\documentclass[11pt,a4paper]{article}

\usepackage[utf8]{inputenc}
\usepackage[T1]{fontenc}
\usepackage{lmodern}
\usepackage[margin=1in]{geometry}
\usepackage{microtype}
\usepackage{amsmath,amssymb,amsthm}
\usepackage{booktabs}
\usepackage{enumerate}
\usepackage{tikz}
\usetikzlibrary{decorations.pathreplacing}
\usepackage{xcolor}
\usepackage[colorlinks,linkcolor=blue!50!black,citecolor=blue!50!black,urlcolor=blue!50!black,bookmarksnumbered]{hyperref}
\usepackage[capitalise,noabbrev,nameinlink]{cleveref}

\newcommand{\responsible}{Markus Baumann}
\newcommand{\repolink}{ The Lean sources, the test programs and this paper's sources are at \url{https://github.com/eybmits/pess-quantum}.}

\usepackage{aliascnt}
\newcommand{\sharedtheorem}[2]{%
  \newaliascnt{#1}{theorem}\newtheorem{#1}[#1]{#2}\aliascntresetthe{#1}%
  \crefname{#1}{#2}{#2s}}
\theoremstyle{plain}
\newtheorem{theorem}{Theorem}[section]
\sharedtheorem{lemma}{Lemma}
\sharedtheorem{proposition}{Proposition}
\sharedtheorem{corollary}{Corollary}
\theoremstyle{definition}
\sharedtheorem{remark}{Remark}

\makeatletter
\def\@listi{\leftmargin\leftmargini \parsep\z@ \topsep 8\p@ \@plus2\p@ \@minus4\p@ \itemsep 2\p@ \@plus1\p@}
\let\@listI\@listi \@listi
\renewcommand\subparagraph{\@startsection{subparagraph}{5}{\z@}%
  {1.5ex \@plus .5ex \@minus .2ex}{-1em}{\normalfont\normalsize\bfseries}}
\makeatother

\usepackage{orcidlink}
\author{Markus Baumann\,\orcidlink{0009-0007-3575-1006}\thanks{\href{mailto:markus.baumann@campus.lmu.de}{markus.baumann@campus.lmu.de}} and Claudia Linnhoff-Popien\,\orcidlink{0000-0001-6284-9286}\\[4pt]
{\normalsize\itshape Quantum Applications and Research Laboratory (QAR-Lab),}\\
{\normalsize\itshape Ludwig-Maximilians-Universit\"at M\"unchen, Oettingenstra{\ss}e 67, 80538 M\"unchen, Germany}}
\hypersetup{pdfauthor={Markus Baumann, Claudia Linnhoff-Popien}}
\date{}
\title{Sampling the Excess: Faster Quantum Algorithms\texorpdfstring{\\}{} for Pigeonhole Equal Subset Sum}
\hypersetup{pdftitle={Sampling the Excess: Faster Quantum Algorithms for Pigeonhole Equal Subset Sum}}
\usepackage{embedfile}
\newcommand{\Ostar}{O^{*}}
\newcommand{\Z}{\mathbb{Z}}
\newcommand{\Ex}{\mathbb{E}}
\newcommand{\eps}{\varepsilon}
\newcommand{\ket}[1]{|#1\rangle}
\newcommand{\ceil}[1]{\lceil #1\rceil}
\newcommand{\floor}[1]{\lfloor #1\rfloor}
\begin{document}
% Lean proof sources and verification reports embedded as a PDF ASCIIHex stream.
\begingroup
\newwrite\pessHexOutput
\immediate\openout\pessHexOutput=pess-lean.hex
\def\pessHexLine#1{\immediate\write\pessHexOutput{#1}}
\pessHexLine{504b030414000000080000002100926fbbe730aa00001d2b020026000000414c4c4f4341544f525f434f4d504f4e454e54535f564552494649434154494f4e2e6a736f6ebcbddb921c479225f8de5f01a9a75d911ab4dd2fbd4f204876718a28a290a8ae91dd6ea1d815886622233b32b240ccfcfc9ee3119971f7f04c047a2e6001a16eea6e66aa7a8e999adafff9a7172ffeb04c8b0f6df9877f79f18757d7}
\pessHexLine{d7f39296f3c5ebf9a7dbf94dbb59defde18f14b96ee986023fe3bf2ffeaf7fb4c5dd6c7ef3c2bcd4f6a5f8e38bb4f8e4ccff48b7b7d7ed7fd4b4f83cbb51e6a5e32f65fee9d36cf9a2655752cf5e45d142aeb6aba8bd55aa861a84e93674a172eae58f2fde35a8ba6bfff74aeda7b4fc783dcbd46c5d12c2066b5b92be892c229ef2ba9520646ad2e05f92743eaedf179f71fdeba779bdbf6e77bfe22d6e67d7}
\pessHexLine{adfeda17f34fbfdecdef17a5a14d754cf4632bbfb58a5fbd0bc3efe9f7191e4af77586cef89717ff1ffe0dfffaf687abab97afe73765d196edb1db5e5e2dd3b2bd5cb4547fbd699f217dbb98dfb6df977f7cf1fa3addddcda0ea65f9389f95f6c7177fbd9f2f5fe2656eea7ffcfbcdf9f6e6d7f572eddde12fe80f367c77a956ef0a1a59b579e1266f5bfaedc24d7e5ecc96ed029f3ebb59b60f6df16b49b7a9}
\pessHexLine{cc965fbebec56126a60bb6f87dbbb96b2f61a3bf66ca5da83dcca1b6f847bbccd8ec3679a1b1790347728f593e98cfddafd7ede6c3f2e3e55aed8bf4a95da84bb75ef582bd7ad0ea853af6357e5d2204bc2cedfa9a1dfbeb75fa32bf5f5eaee1c1e1dda57fb47ae1366fd36c8117eecb6fd1ee62f6e1e3c51afe91d3ebee65a565fcfa714687fde5d7bbd9ffbedcf8ad357c5acf920b2bf9dbcd22ddfcf6f2bf}
\pessHexLine{ee1b9bbcc8507efff6bbfbd9757d99f92782fa6a002ed6ecea55d9f8f2626dd656e615e161f5cae9a6fe3a68b9c0102e16ad2c01c2de61faade6e03fd2f57dfb262d0f5d7de9961fe7dd3779efc7d62ff3ee4380fa717633bbfbf8b20ffff9b5fdd7c51cf43bcc1260ea2fe8ede17f7c93b60b66dfac02025da2f51f7e6fe59e9dbd7250efee6f2edbeaf5fcf3c5db7c806a176df401ad5da0d1f78b597b09cc}
\pessHexLine{f7dbaf9fe78b5d583ef5e9551ce6f3bf3de7f1c5fcf3af9f6775f9f1ee521f83a8781128b369ee421866d3e0f57cfedbfded651a6407aedabb50c81b5abd6b4b347819a479355f4064f6e9fe7a996edafcfeee422de28f567fb859e27def2e610c8fadfefa5bfb72219e3ab4c988bc8017acab997e994681433ecd6ed2f58562d9bbb64cb39b56d7e8afcf9677976bf331325eb6594efdd5442d1fb99e74411f}
\pessHexLine{3b34fbcbeddd854ce03022c067de5e80be1c46858b37fcf0c6fb1efe42ef7be166b7de16041cdeb67e9b77be7ce30f6ffe5ff7e96679ffe91bbcf6e55b7e78e7358ffb06ef7ca9960f57f72e337e8728fd6de26aeec5d05906a5fdb5cfe7cbdbc5ec02ac62d3e6e102cad4c74b2a1ff185974431eb26f18d9f1218f1376c3a7544ce8bb6bc465f9769f8143ffb8e43f64d39daa5341c5a045bbe9c55b0a5d9cd}
\pessHexLine{87d7f3bbe5dd4b82bf5ff1412b00701993de5130e0c10b2b78f7eacdcbbbdbebd9721fbb4d7862b948bdcfca45dee153e3275d083f3eb677c9371c7aff722f383477f1f7fb946e2fd21842d39703843cb5eb61c08b59ba9efdeffdb596673470a4879e449f1ea3d585ec71e5b9dfb44f73faabd5c6ea8566c5f1b62f44f88f377ea9f977b4f57aa97d91ddd66f67ff982fbf9bdd5c84679f6afa2293656b69e0}
\pessHexLine{6740c7cbc0b02176fd1d44e5ee3695f6f2014a1cac995da6f915037f5072a1b5ac3d1d8f8cfcdbaa19dc0119deaf37f3dabe795f0deabecd97ac14fde7fc7ec135976f3c28df560d11e5a2be2505ba08f91e5370a1d588132ad055ab71f94696f8a8e57164be91a2bfb3d9eff8cccb3e87d4e78bace3ee29b91e10ec37fa82bb4fe9fafa5b353e5fcc3e0c6b9d9f67cb8f1752b2bdd677dd0ae2c5405c2ebb55}
\pessHexLine{f3d0f4cff3cfdf24123d4ed0ed45ba5fd3f2572e375f5edd8396bbfbfc6976c77cbc6fe004d70b3fdf52c7b16efba6fee39badfa3e4cb037ab5ebbd03c3bd9fec54ce4e4b0a387bedd78ec2af956b1e9e0537efbd63a2eb5b07b52cd2acade7d4cb7ed5bc0e986164b4353371f98da75b134c4d306f9f9e19f7e4db52ea0baddfd77b9996fe79e3770657b9fe2bf41cf374779bb1b2fffad1df8db7fa3ba32ff}
\pessHexLine{d816eda2abfccbf6e976be2039bae886c4a6d9eb0b2cc2a4e5c7d7f3db2f2f3f2ce69f2fd7da0c3eeb527c70bbd12591ee655b7d581bba6cabdc1fff3614f2162aee2e31f4a708fd376b7fb3f0f1cd543cb0f7f67b2a4fdf5f3bd1d8905378f7b5adad7a7795217aa1c6fe31bb9b2dbff1587d431dab8fb89efda37ddb4ff8661a166db50bb9fa90c139c343812e7ff876ba1ebfeaa2ea5e0f5b6c2f5319e6fa}
\pessHexLine{6580f35e9b9702ca7bcd5e3a49e876e8f7efeeeb87b6bcf872c74ee317ce61b95de099fad3b762bbabe6df7cab4ca7ddb7bf7062d2eebb7f93c61fde1cadf6d975fb662ffff4f6fff04f2f5efcc770b4f1b7b6b869d7bf82f25da72f9bb38d3fcf1380f00b15b5b12f109fa02651f3dd0b9e9fe4c1c817d0f59fad2c5fac8f4dfe3f2f42e0594fc4f159be6e2feafded355e60d95e2c3fb6f9a27dbafbf79b3f}
\pessHexLine{0fca5eac94bdb8c52b42c7fc66ade6a1c1e3ead66a5efefbcdea7178b81747ceaaeefc8c40fde56e76f7f2755a2cbe7cdffa0c2cf6b8c07e574f935a19ed34d9958b9a28bb739061ea335b277a9ef4c844e9f5799689c203a4f979fe61aa3882e5134457e92cd31ef8e1a6decec1f8274a3fd8d834f19f67bd2d679f26befb43b2cfd3a45f3f64043dedb1878ca2894f6d2d285e715de9498ffdc265af694ffc}
\pessHexLine{b2de3b789af415f1ceb447b6d385a63eb1226813a5b7b7cba73df2eed51bee834f1426a8c3134f906e952b01572bdc37f5b9d55ac7b0c975f7b467d671ed690fad67cab31e7a87c93ff91d57c9e8d3a4af1e3735a6c9bf87614c1fc97dbc3ef9a99bbb59bb99ac6436b1e1d571cca3b2eb11fd13a2cd357a6f24aeed492252b5297257cbc57d59de4f137eff71d1ee3ece4fc49ab5f09fdb97b19fe198473fe0}
\pessHexLine{6d5b7cba5fa6939e7e2df62ed5d9fd1d47704cea8a9badd43849f0ed75ba392b74356cf410028d8a4ee9d67f035b0722fb317d9a5d7f9920f8f7e1f8d7b6e09f86a4ef014e7e375b2c3fd6f4e5cccfafae3fe05f961f3f9d91fb6e76734ee2602e1e117acd48b76bf447a4fe947631c311919fb89c78b36baa47c41803dab92e822b8215ef4db0237257259d13793fdb75b7c744982d7842e6c1151cc0ac5332}
\pessHexLine{8751e194e455fa747bddce8ace86b99c165fce088e76ec0616bf2adc9e3a2bf66ecfdf6d090d2fffaedd02bd8d0cd1e6bd5fadb6a5ceca0d33317d686705af10e26eeaf0bd676587749413526bdb7d04893f0ff98613858f61c411f12b420db0b071f115424fb3c544b1510bdf173e8acf47e4dfceafbfdccc3f9db68dfd07dedd4f69faa79bda7e3fe970b6250f71e209c1698aaf7810ee8cdc227d1ea8ddb8}
\pessHexLine{d8d0f5b3e5dd79a9815ddfcdcef7fa6680e68bf3926fd26c427bc7f8c271c9b78bf907b0dff38257edbfeedb6927ff20098eb93c3f2a2bb1fdc07f28f788add21256743751f81e0072395178ccbbef8912ab4c6cf54dbafb6da2e8b4a17a907e9b6adda32b23c22bd2354d789a577b84a643043b335f7fbab9bd5f9e1fe49fb9c643fbbb9b2077766a0d52d37ceecff3cf531ccdc3dac01497fb207bde936f4b}
\pessHexLine{4ef4cfdb8ffccffdd59971f1f7b30936f1f0c013da7e4affed2fcb9d961c017707925306fa97058c0696f00b26f8c7b36ff16091078b21a745a774c3db8f695a601be00d51d819e57f5ded039db588b5dcb4aea25ee0cae5627e7d5e90467b5e6ad2dcc357bc6bab0a834f909c6292dbf2ab15d6c5f4077eb8b9ffd4167bcb88e71ef947bb9edf3ee1899f87b397d3e5a7858ced27ce9bdeb6f4c499b2f5c4fb}
\pessHexLine{751d87273cb148e5290a1667c1289cc6755a8cf2f047c905f1c4145b1c90e324c18ff3c572a21f1f64e96427884d1b8b41f47ca45dada400429c03e12bc145ebb3df27084e34dc95ec396fc595c2491d8ebfa7a9919e4b90537cc5ca55bd5a2cd29773829f1a18e39417250f7db56837e9acd8ddf2751aa3346fd2e2b7b618b1e523cbc587bf7eb74837e5e3cf273df75a8cd16f5c6280ce23936e5feca75fc6}
\pessHexLine{0501c7ceb7f697b49cfda38dcb3c46e51114be161d9de33b32e75f8d12a3936cf5ee23e3f797397f3c33a557f63bc65bb6245e01a6cffa97f3823fdc20329e6616db92bf8f2c23bde541c8d185a62d89332fb7111c998b5b523f3055edbcd8e192ee71b931bab725f6f634d2df921ae74b83e0cf29b7eb930a89094725e08467f57e7c11f241669420af8546bb6947e6cceadd8eecd8b45d0b8e53dcb5d05fef}
\pessHexLine{4f53d5ab19fb7abcc78758740647adb614c68d1130a6b679ef277fbebf613a473d1cba3d427de4a7c788b0fddbc6d71cfe3624c0bcfae95f5f0d9b086d392bc77e3df4a0ab5f1e361f4e2c5cad8468b1cb7b2629a4fd415a09dc7cb86eaf678b723f5bfe74c37ae7879abe9bddfce94b5eccea77dce9bba967058ee28b5dc90922572d2dcac763bf3f90c9153b3826c1187e843b6cffbcb7b5b6fd1302481db2}
\pessHexLine{7ace0a8c7e0608ecc3ef8756be129acf5970fe35ffd825143b3faff2b40fbf64c8f8d9df9c5cfdf29019c567e1655f0ff95167c5dec26faf4fc58cc9ce077abe6ca3428bf6b8a27e4e6e7e73376cf11d9bc13b92dfa7651a91f852ae67e5c802e9aed8f7edae2c66b7d436ec42dfee6d75ef4a3f10cad1775bf9ca632b727b72b3df792c739f3dee0aadf2c7a675ca4af6bce295dc84cffd65019339e628b625}
\pessHexLine{86a97db69fcfbfd5c3c66eba1ef18083717c375bfef029b77ad487bd9e37d6b66036c1faa5ae526f6362fcfd80d0ae85064380be2b7ace93bfd39ed77b56a7657e1f6fe3007a6eff7a7c33715b626b66eee3ad1db1078e7bc207adc5563e7758f31a1739edf276c44e78efb5cc83073f4ac0b705df6e1fd33b25f48ef5c8f7b741b705562f7356d98af99d9e891ba963c163ebe7d301e498d0d91ea5f4787f52}
\pessHexLine{6258493922b0688f50618f443e0a0c1b69f897110701a91fea8776f48743e8b9f7d3b8337b14fbdbcdaccf179f8e4abc4d8be5ece4f38fbfbefeb8b7df762872b56cb7c72516c06ab4ab4366f528f330566373692375b8b8b516614a6addde4f3f6abfab417975bf9c7f4acba3aa5612f056afe01a8fc2c42d99ef60961f46254ef9abb5c0fcf7b1df5eddde1e03870f12a3dfb80add277ffe1eb87f7977f2e7}
\pessHexLine{91115b093cc4ac333d4017d216a32ffa30b22705fedee88cda917e58a1937422860dbfbe6bf59491ac7f1f9d57ab15840763ffee88211c489c9ec707a26f3f7e19a2f679c9e3a17557ec682fef891c9f14bb42678c685f9839336785ee309067c57eb8a9efe73f1c99f07b62133bf8c759de4b523f26345f7c4e8b732a7fbcbf3e3748c702c1aec49bd9effb297747a4e0541382e5f937dfc4f109c3443b9cda}
\pessHexLine{6f94fd05f3edba4d106ce7baee5dfbcf5626685d2d564c7dc741fa98d5ef8abddf4b483f26b29707bb113969ed6b60b79f827554e03412d9929c26743ffa3a0799ee1b81f53ad0ebf9ece68486d5a2ff88c0df3f82371f9f678303602c3c0e861f7f3f8a2657bf6e31d2931ac6d74b8ec88c74ea96f034a913507125b2429ec7a9db46e2aa7d4a0867e56e44e638de5cad36ff88d79c1d59b158fdfa767594eb}
\pessHexLine{e0d7317abcf51bfe1cfd9d2f77da34f7044ff5c52076b85db4f9ed11be8fa85af5c289b9b6fef507d6943cbebef0af6d0ee7ba98951119a6fbbe81d8cd117cb49e616351fe51e4b845ae7ede2c869c69e7dcefab9cb4e5ec0888f8a9b6747d640d78f5e36a81f568bef5b600b1f7b105e041e6615d65122b9eb008b31259a7d89eb2cbb51000fcec540bdcb738161c56bfae567f574bdb47876825360800848f}
\pessHexLine{7eced144fae1f79fa1e37dcad7235f321c965c6dd70f4a0e0498e97866bdf30d0d87a70d7e1ff96958d53cfc7dbd193afffde4003f6e84ae38ff19b135dbbb9a5fffe3c88c5b75fb6a11f7f4acde961a81422bb187a5d863516347e2e49b3f486d2dad8ec89c7bed6da27a3722737cda6d7e3f4146d6023bbce594d48fd7e9c3fbf4e1f8ead34ae44fa9a64fc7b0efeae72155f9d4fac183c8e023ce75cbca54}
\pessHexLine{569bee275f786dd6c796a37704f677cf0e24a6bdcdb9fe5bd9e6b9b65652a77679b665a6e91b2e373821f117ae4dceca99a9fc20759c52af648649f1afa7353de2c59366b596189bc76b91e3c4752d32a0aa77ad5f9f60085b9e1a5eeadc603cc88dbed520737c99784be29caaffb72de663ef0d93194a70d747bc7128b31aa861b7f0846fdf1639fdebe3eaeaf1f15a49bdbe9eddde1e0b890fbf6f56f24f89}
\pessHexLine{fc72db60c175fc5ddfcde7cb933f9ede23781418e6cc88adace51aef8a3af9eb7fdd27f861bcc9498955e2d4c1cfc38266ba1ed6c68e2fdc0d9c6eff3cd8ee2f4787e1f15716b33efdebd5ac1d5970445ccd29cfaeb98a528e64a60e42eb14d79dbdefa3afb2113cf3f3bf6176cf17a34243f60a21fb312b7810dada0f1f9539b9e6b82d74f450ec8ed4eded62fefbecd3288d58cb0e1b61675eedf5fc1a1d3f}
\pessHexLine{ec080dc7c36e8eede43eca0e68e330f9e788d02960be96fa61b1989ffef1f755b2cf99cf5bd3a1f5ced0a763b6bd963c0905d6bfafa3e1d83b3d561d78e8af33827c9dd106579e76c2cbaf04fffae3fb7181ab8f7b477b7744568e610c0bef4aae47f18cd4aadfce089d9909e7e2fe9ed8f1c0bf165ae5b09d9d38034038e1e81f44f0cf69316af82323f26ebe3a42cd8492d3a9367bc2675f7b18e133e6bcea}
\pessHexLine{9f734284616f8ec7edb5c81a189fe03a5ceb7ad8ac1f5b12a1dcdf673775fef9e84fadae48fee94dc47743cfacb24daedbef477eff3cb8cdd32ff09905663093db624c66030f8ec6835d9191861ef1d088ccca68ce0a9c461310595bc3c84f2750d546e0c4fcdf088c61a68dd4c8778cfcc449f3f3fcf3f1c491f5ef27b2d81ef7538f1cc25809f0c3c6a0e9ca21110cdd1ce3de2bd87e02449fcb0b78c0fc33}
\pessHexLine{b2cb13bf1e1fd5cd4a17f34d8f6db75ccd3edcb4fadd6cb9c9a73a9a4db292fb731b35cd95d0c8f3a30fc3568f1acad570a3c948260a5c0f91def2cb8a2e9feae507a9ef670043cb234bd38f12a7d68d1f054ee6273d4abc6ded7a5ce0c4eaf3a3c0e32eece16c1ad6c886be3cba54b1fbf36966b0913b31248f026b077e56802ef57ed9ceca4d78a713db07abc22ae36beb1b9955edaa23fb6d1b9153dfbe9b}
\pessHexLine{8573c26fec0a4d6bea545fee4a5d5dbdda9740f3f3fef2b41dac7e3fbe83bbfaed4831a1070670fde1e5a6b0db3a6d74c83e3ec6308e3f3448b68a87975c28412be96ed7534e7dee22dad7a4ef9aff061ac27b45beae95f552edd735322c953ca389ef678be597974788ec939e3f9a1136b105eee7bfbd4694d9e715cf79fee5bfee27e44e6c857f5eddb6e74cabbfdee7d992cb0607294a131b78d7b8407580}
\pessHexLine{df273f7dc4e74d7cf6ea73ba7dc6637f9f2ddad70c195dd2cb61f709e2ff6bbef88a261ee7ff33bf64af99af7999612fe080d93ea5894763fccffb9bf2cce970bca197af5911e9fa3a5db6d52391e9e90d7201f77dbb7b76affd72d32ed6718f6d1d96e07956336feeaf97b3e77bd7ddc6bec6d2775bbabacfab0f7c76535f61284f1fef234b04c71fa0963778e4fae5d1cdf4c90fbd7c55ff73bfeac4931f7e}
\pessHexLine{ca781d6be64479bb730d1c2119a71fb97b792a09e0cc336b873930810bb571f4dccd539a18764596f3c5739f3f9602faa4e7a787c4e30d0c48e25dfb30bb5bb6677fc5d1e4a6b1069eda6d839aa73e7435e31acff08130ebe5fe9ed1e8a39342fb46f6395369786e60064f7ae2c9bdc0879e3acd86879e3835fedca6b8f6a722d75df9e94e72ef39f2b727bfdd13fa7aefc12798e5de934f30a5bd27f7d7aa76}
\pessHexLine{1e5a0c5d80fe5b5d7580df5ffef08fb1f73bf2c09f67374f52f0108bdece4780c891e70eea481f7d6053aa7e88414f903f4c6e9ef4c0b0ee97f693bdce3cfa6fbcdefabcfcca9f9e9f6f0f0f7cdf6e971f57237850b26fec81df6fcfb74d0f7066bd6347745af70fa20fdff797bd9ca2d34f9c37a4e3e2241ff39b519777eac129c0e2c4b3dfcfd287f9cdd3754e815d3b8ffeed66b6dc5b363b2b7cd6771e7d}
\pessHexLine{e8b9aff6f2c81affd18756a4e0e591a5c409e22f8f9e617dd28393bbe5640327ca053cad91c953e7640b939dc75e0befda3541c833faf0b1d8f4f407f36c72474f77b76fd2e2a08ac571c149ae6aedee9f243cdd4f9d05540f82c32ef44447bc92dde49d4d7ce0ed94de7ddf6eee26ccaa95d8c4f75d0bbf6e8be5accf26bceffa81376d99ea5e8ee851f9b5173ac7e28f8b4f7609c71f5b05dbe73e7c9ec19f}
\pessHexLine{6860b5d5f0bca75ebe99d53a01138d3d0c3304c7fafd996d1c96a17af2c35ff70257f7bd7fe5c35ff70207a77fa63cfb24b4b2f7eccf2df5a73e7396489e7a6eb27f3cf5e0f40879b285738b00671b7893ca62fee4e7a7ecb59c7ff4e5e1beed535b78f620bc8379dd7ce593cf776cc7ea6e1f7d8e7b44470aee6fc9fe747332183c12e9bb976f5efdede5eaf83f3aed5f67f5a67d8191fe783dbb7ddeb343b2}
\pessHexLine{e062767772fc273ffff278318d673535b66d39bd9573a33aa1a5ebb19975e6f9d13d9333cf3ed44aecfdae3db389a16cddf327c65776ded806fc9447bf6a52af5af88a49b46ae059bdffa777578f89103ff10690674ca0a18da17ac5f326d1d6f3e35b92131a78ee3c60130787fb9ef2dccbc3fa1d4f7afc5c4439dfc2577ffacbfdea334f7a98e7099e3dfccf765eab870f727abe662a8f35f7759dbc69f8ab}
\pessHexLine{be77d8051edf961e7bfcf163be66cab1e2f4d73cffb099fd158f0e48e56b9e7f8ec7dd69e06b26c3bb56ee170b82b18313cb4f69e16ed8ca792e94d96de6b9fdb169e16b66c4a69567baa1837366139f3b5d596d4203efdffff959716378eef839a8894f3f67b4f8dcb37cf4f0e01c6cf5d5183f1e7b9ad765f4ebdde3194f7c940cac3eefddbfe6c9e7d9389fbdbacf4b9e08795e8ffdeda61c264e4f7cf67f}
\pessHexLine{714970bfdcdc139ee54da6533f79c8925a5d35cd265e9572ff096c60d91e99c9c306d2d0eac51a5d8c24ca3cb9b555347d7b7ff7b1ce3fdf5ca8d58705ea4b75e4aad2c6053b717586eb291ee17c93977c3db6f5d4a032add50943f2d71fdfbf3c7672e8bcf4539c069f7b93961fdba73492ab70fa01a6e7bd6b076513a63d3b2403fd98783a79a2e6d1a5b3a3b20f296da32bbac79f3c520e62ea335faff5e5}
\pessHexLine{573cfac4f15f3ffd0c854f54742e5b684ffcf008ec39d9f50afcf8f2f0f1279f3160eb277f6e43fdf8e7287d86b6bfcc99d2f58c075777763de3b9e70cda16bf78e2634f9a508f4f3dc150779f998c478f3cfa8cce7c9f66d7e313e56fcbd9f550ddfe91679f494b1f1ed8e4299da5122bf9c363c6fb223f82619fc4cb5b126b9b1bcbcb3b21fdf2b02cee8487f62f2939f9c899b8b42d3c9c49399b1f333c01}
\pessHexLine{cff7b0cf37adabf9c050156f6c5bf088e4c3aaf6168478c6c343d2fcb35a1856c45f8e2c2b9f7e6824817178687df1c9e61cdd1ffee9c58bfff823fef8c3ddc7a4acfbc3bfbcf83ff81bfefe7879fd56ba248b7d40e20f45296d5410555521752ea137ef450e5aca9e54ad52f9ec83d4cd182184d632f8229a57210bab73357ff8e35ac7fa1af47f1e98f4f78d67c1978f5a5c74c67763554443599668abd4b2}
\pessHexLine{1459844fba74695a69311553754cc6e5d46c4fc944e79c6c55c9432debabae1f3fed519548c606d77c522ae79a9a32a917e15a295109d98b74a10951bd8a251a9fa5d72a855ef11fad6a93e9bcaad531e44785520a7c9aa9d5c756d06921d45665f3c518bc478da5582b95eecda99e5ca8b12aa34312ced8866e8ee715b2280140f4e317ca8096b2adce1727a413aef4083ddaa55af1b5b6440f4dd27bdf6ac0}
\pessHexLine{7bb5661b3a232ae38a557682c2cde5df88cb8f8abba9d9bb1e5cd14dfa62f1d9de29678cf4a604dd75470fd61485e9c19a9882732d4a6d8b95d68636e54b87cae58b1f59ea6e3347b536ba8a62135ab4d688d41db4387c5989d27527f19541a13b8c471fa81875552e3711153bc6a5c97a372a55b53646299dd6dd3bdfb475d605156a0f0da3ec3a06aeb6889e4f45675f8b165a607abb924daa599d57f9fddb}
\pessHexLine{efee67d79bce0d361ae56271cd4685aef5684eb6e0f08fa54383f4c9ba06ebd42540477149845e4caeae84aabb99a071b8b0e6e7f987cd80760f2be9de1a8946a211aeeae03b269749c6686b34a6b5aaa626e8ef3257b80a23d12b4914d9b49ca2f3e66e33732be6aad1ddb9000347ff69af618e2aa6568bc0a472d954f816516297304cc18f3545c06eb357cda689fa5687c3373d9b72461f1ae39380f32a35}
\pessHexLine{b6186a32027e071e41a9d25aaecdc5d46b172285d24a8ebe1498728c53a6cf0f37f57648577a509922c605f69fa50db61a4c182324fa2e2b2b1ae64b14cab6527d88121d5da3c05806a1a36f45155bf404950f87e4379f598ab731988ed9df05fc8dce59c39177385f984e4e15e3a675f1b9868209a3658217c45416cda11fea799d3fcf3a02f5a7cd781a97420aa6794c97e661e3e84e694a29dac02398a4d1}
\pessHexLine{01a2e2af25358d6964e104abca8829b66a5d27cc9f87424a5b5f9945b4261784ab908a0ac9c78af0156dc0e7c3dd2729830c195edeb7ae85f3c2081d38060adf9da7ab7cac81b9d15dbb75d2c4685c4bc254461513adf5f8c14825b389a566177b40cf2604192595c5f09adea349b94ed7fd502e6733a1d0c5aa879c64450445e44c42368729a693c65b0858564f15013960c863d0dae33dbd414fc422bd2813}
\pessHexLine{546fddce389c39d8faec6a149c41826b3588e3a2495518d574ed52013cd40a4381e7cf1981a63a9732828416bde85452119375ff720f1ffca83616cb41750168218416928c01aae16f23beb861e2b6de730b08b1b0e6400f8dce91bd5a601a67277cf2c37d6f9b40d37b6fc2cba48d69d5e8862080192b6db3aa5bf401beb9c56e82e0142f080eb5c06ef13f0cdf4a4d573994657cd48b21abd95807a38d183d}
\pessHexLine{a19cb2f08e405bb6fb9685cae85b803046ef8ac0a71a6653f6566a800d5b27f4f0db547e5b5f92b10972e8421828c29cd7ba65155c47148f85b3172dbb027881ee8f113eab45a033440b0cb8f30ebf0797d214b5cb8fafe7b79b79ec9a0062f0a6759b10eb74b646a5ec45f41503593cdec02451316d43f61e3329e25b4b1d02a301a899a07275c9fdaab4f6c67e848309c115b8921ca28142500f70c8d13b21}
\pessHexLine{b20998c0c01215df6a3ae241f0a67aa1d9d94088c24d701bef5ebd613d9b4de7c2a5c32d054d8c00302b92ca050146419bf42eb69cbc0852605031dba2a087ac30e22883c1284c0801c066e523d46ea6518b5e22b200926584cb88eecd98c836ea2438d2c08508a35de39d5a843b46bf1a62a58098ecbbf51355b6ca6b02b804cb75d2472fa180026d170ad4c3811f0074eb64e1214a09f491326132c9acc01e}
\pessHexLine{0c8282d30019c2f62001409cb793beb78013b575d1cd4d47a3438b81b3edb1dbe62b14b780cf444cc51723802bfaad905ced98c6356bc425c402bc6841d4ab7ebae27595950d9cc940fce04788f126fbc2e982bec600030a57f80c447384df16109343e92a56e08fe02da675cd5d3b3b5df303137da400a5a504976fb3c6ac058d691e8ec3f6aa15d031a24016a6291110fa012eac750220dce0558a08e874f5}
\pessHexLine{64cdef8683908feaf1d11a483178500044034ceaea1d604422fbf0127c52f7d2a1089da1ba474c92c16a44c61462f3728afa659add6cc57da72a2ca938b4223abe1144a7d2cd776193c98030112e223567abcf09d4d4e24b016e063894a49fd0d757f7f9d3ecee6e1b5201ecda0070e654a44b06a1c0ac426487d700ed707099884605ae10fc06a01fae1a1e156844c48e786927f865dec9b1e336c0421b50bf}
\pessHexLine{8c06a14d21de60ba14afad8263b43d221a0a5891d6112c5700a922cada8c798fd146d7ab0966c48262bf0d15bb56b5431f5523a8a0afb4806e44d39ea442d04b3e21bef70c9c274050108781adb4c404cc9ea30dc3f6c09598877e92ea9b3b9688db04f9e4141c3d3caf5032ca08b225aab19e7ed885e040341bf09cd6e80ad741d301e2140c0e98af07fc658aced9e613e182411f451500c218c49003fc0f02}
\pessHexLine{6f029043cb063dde105101357c354d4774b826e32d8274534d2059abfa538f0aad16d5825649d827e23a9805429f902a82a8c21949977d68e0d5aa390fcc045887ee908cb946891c0fa7edde35b17b6b1144a40ec0107eb629299233a0cb3957e0357c71353227504853bac3644e1953a965382ba07470af7a8477eca91bb28b1fd1bf28e06a982c40c2e0a6c0863e619e70192961da888aff18098b6c127108}
\pessHexLine{aeaf359780a73a6803d0b83aa7ecf13a810d5fd556c28314d262cd21945069bbec9828592705e0e2011422662ffad71af0550d6b845f0ee87a1dce697cff71d1ee3eceb758792259858b69604831e6040498ab408ce934be0c9205efd29c52cdc00cd185c61800609068103944de531affdc36d84491eb0371d506be0b57956c82457703a3c3b0f9166120bd00afc40cd0951bbab3cb8418ea355c5c3d3968bc}
\pessHexLine{f861036d4b2fb90c71b18b82690ead40386062027e59028c617a84e6824468c6eb5bd01c1008bc4cc9bed57e4ac9d68aef068728b02422ca8ca1b69889e87dcc7b957c49b601c62b0506653d3e8d70100e0c1e4e280492665cb7273f88d737dcdfd1716dec8bee10133182fdc1a2c1b3e0b4101c69b1006ec924c02b441f1b813c40da4ac0cb8137e8220c00bc3ba56ad8a66707ee682366eb5115ccb3de38bc}
\pessHexLine{a100af81e01a70027caf064300a4008dd7206208058a6b8380d918ce548c1cd5f6f63a6dba50582e0f023982d421f6546310610b3f0d2150c2eab8ea688313c144e0c80a78634ba95c4e05063c427eb6353d9e54dc44f45a25b8b28df4f64ee17f8954e0f0ad2dcd07409a04b3031dd00ab4126c4be3edc0bc8304a200b96d27fdd4a10dfba0029c858439c239042af02098828ba8c22082c1a28385d3029516}
\pessHexLine{e84b5bb4e7e26c963a8664ea294dff36bb9be5ebf54d8f9bf81295d7e81f8199014a01734a05d60acfe7818a6390a647b822bc0ad06256f0590034086b2a075f603067b4adeea6d8cc8f664b5270dca14b00112d393fe0e6bb4324c5ff1118534404913b386585bbe23cf1fc4aa042f8a9476df775b61c5bb5eff00e5ea8007cd9007b4252e83f20142ee7d90a809fe0d5c17940dc65b1051ede905682436160}
\pessHexLine{9b7f8c639babc9fff9bbd962f9b1a64dd7155132f0133c5db5d9f85025c6de186d8484f7052c6af4b82d3a8bbe4c39030de18395d2c0d8f0627144c7a6c4ce23bc0307481811a03ccced02670034dfb497f0e67071e0d840b8f8ff10335681381170c00dca0c636b5e8c28fb6eb631ab26889a6134c0fe8e8695e174310e06181a0e56948ec0ace186b3850b6cd22aa1e07245efc1c0f9fb31357bbb0260cd40}
\pessHexLine{28c50650dc50c18b8c2ec032919f243bbeac4784486046e03b008d01b0cb6c336231e0a41ad1f49a4b435bd038270db0c881355cffa90d03e40b2907773f403ec1bd54011896f043212a2de88c43358e6baba68da86219fe4d086900a70e636f5c6831b6b65af503cd2df00022f85ce0d3436e082b207d957c339a62b2ac506cc626dd4f4325ba2d2c5ab87ac7456f60413058e030603218a6026f461cac1a51}
\pessHexLine{50680f3dd2285f2d9013c0396023f06905d91ed135dc2fb0e5f91ad842d0a06ff06d703329c6827190c2005700e716954cef855b1ea05b3982c3372ee362b03a8cca8e680289618ddeadc8a8e1fae0d724701286591b1076adb9be058281590692d46b3288c14d001cc2aa93c4a015762aa2cc66f5f288b2abb2153e3cfc49ac0a80da91b4e07f0420bc14a487ff8bca9824325c12fc92cf0631b803cc6bd13a}
\pessHexLine{8012824e93237adecfb61830865654c400c4c04814adbc412fc1a38219a275f8a008700f1c067f2e7500352d524a6d00b51d78da58e701b76fadcc39a0081f417680c39aad0057556803e78ee06f11dc11b8b8589605c837222fe82110136623dea483871ffba007e8bebb450117005706dbcca05edd27b257902e9f235c0ffebd6489d82011093dfacd64800918748b889511b4d79c53b4b77811bb81cd37a2}
\pessHexLine{87023f0637d3805c1094b408b02d0e8ecc12e6da0c625346d7f6ae74011fc248d5cda2fd2975abead51b7dc6a023b90b0bcfe38b0c6007096f0e521719640377775d0d1980035eb0a76a6bd55cc78e24084e8ce97bac5fbbd1c620c44d959a30a9b2d708ed0418b0254c99ac013d610316003314d078d81a1075c0f4c4e0c226dc88b63d2bced66162c4562b0206105feaf0d61a6118130700a973eb17ff8ac9}
\pessHexLine{1733dacec1014ceb6241565a75321ed5f4b009babac2622bca6b2062f06110732ee4c11755cfd570d80ee6a001133008825d2501a44db38d4066ce48702340a936aaebdd367bd44176c36d15785a09009835b84554084880823dda0c885e93570d8e30219c69b00298434b9a28271debbff57d72b76d7559f586e824bc3d10033831e6745356c21062ad09a4079f23300309c938e5930434829f455f92be2bb0}
\pessHexLine{d5702c5e6d26c4fa18ea06bec019b9c64566bcbf8217ca5cbdd211ff88495fe162258232a833f051ef2d223e4a84e91e448846aa3aaa6c088f696bbf1c431081494a8d08f4c3827e46c8c40757b0058022604ee3e06973347825ae1a6262980a880542d79b1dd576d5cafc6675bbe9c6fb6a6e4ae8de107b7372b001f826d361783280fd62d400993adc57140c02460378036b5a08c25f4b39aa90792177db89}
\pessHexLine{1598d34520761807dc1f4118e0b31048a4422f06c7448da262879fae00b81e51d483b603fa08e336cb455baa1eee3a7cd8fe5a172079f4582183397155170ca8016e48222403ad182780d81af06f705815281efed9001b007cfb94d0170aff3241e3c1ee17482b4299cf01911d74d4c25912db58092f1130f105ac20718b0f8e23e790bd0460ad88ac880130c33241e7c38d229b391ae173e137bc4348ce06c0}
\pessHexLine{0788c3318345a48a7f43fcd4de3540916254e47e78e18a9c0703301da0efb4ced51e759a6dc22866a420d3e7ae8b315e58e1028c3e820b0fa1554bc01d8fa887189bf0890a985bfb61e8a1dbf509baf6e069d3aec3131691b9be855e045dc1dcd0c5015863f4402a04c06fb5527ad8060ca6f90cfa8b8170ce953641e3e10eb5ac8158db3bd00410334c560c203806dec432ce7898a8ed1a8e4b36768206c505}
\pessHexLine{7742c40558b7933ef3edfcfacbcdfcd336743096ebc2d10d6beee041405b9a9cc983a5831b25ce1197d09dd02d005b033c8fc40c03310b30563941ebbbfbcd471a095c2010003033c137b9a2016e89ae4cf07631b5c00dffa00d37ae0d3a3bd461ed037aa5d2a06a67d40d17116e81ff0e5f6dbce9199f06e7afc039d071cd0927b928d24377084ed1078b3e96e86a104653ab6d98c222b87246ddde361a7334}
\pessHexLine{c08542e1c6634fa4b9d086f101af75984cae15df805541ef0db372c01c81922d832ddcaa39f771dbfd4802018e8c5901075abccb4a238802777b4c8e6c53450897321920da0ca7d630998321f94057f7a4d51955576d797fbb95051760705ed3ac0a87038cdc008d049509a153edda82c0259332489b05b886b1626eb80e26041031a26cc1db60eeb796bc35409543fc06b7d17055f0fd5903b600ecc1c00cbc}
\pessHexLine{27264168ad597c6007048b88245c3f2e08591aef745ad760e7b3ad6502b44a9a0e837615a88f5b301875502bf8cc2c841706c137823dc102357315809a98c9000a825014eab8aaad4a5f1b1881499603c9bc00804568853f6cc9d798812b0d4010201f88287c662035047886ab038ab2c51474b21ed7b872295bc97ef0492949c238f88bc82438d0389ff12f59e1bf19682910040a84c1ac1be654c244c13763}
\pessHexLine{7ac2b9b77175bc7176b3bfc95c07892112dcb916007f08aa5d0b83b05de030491b9c07d5813741b7833534b8374588a322a0f6b8aa83540429abc9700a5e29181d900308b4c815f4c7200e56268090af31a326704bd9316153e0df304b8167cfa85b9fd1df2ca332b302812b07c44d103a0b0a6c40061d334a3066f4874c082d0d6a2ce8bfa420dc0becadd67866a23c942cd9cc1274a375069e38736b980b46}
\pessHexLine{29819e5a00047c8b88c9c27b402506179033664051663426e5d0cbd68da89bddcc963b7e04f6254be0a22340916542167c3202381089ab603e18504c14c5ad6b3021786b665076cc0fe7e090533ba76b6781b814b02895ace06a34dc2230ac8fdcb28b4e21b0c802762799f0ea10ef126485f30aa6a045cc084023fef171c38717dc6c119f02ba9483565c2d40e00a524b4c13e041901e1821504346ffc19d91}
\pessHexLine{e880d269842291f06156b5925b99a0f1befcd696db90b3c16e997f095d8a2b33b9827731ef071f28628739462e114a668ad003c1ff546e4649c38495f31af79206812c75eb08c8390014c0c0e1e6d1596038200f268195c32d620ea19f81e24dd1f854786e908a0207e7cfebe33affe6fb521185f9792ec9842ed4085dcc69b53d02b664c44c59f0060ea8a102a1398359c4e43dee76e5a6ba3aafef4dbafb6d}
\pessHexLine{2bd5d461b647804726cf92296080225ad23ec0cb20927ad0ca02b8e611bba13569812fd7190fc004a339afefc0b9600e00294744ea5e5d211972d9291ba01b331f0a107822d81f062d83812224024481ad33b9022c63824adeadb79d1d6281ea9ae0aea7878527170bb015268b0f5131492001d4e3db0a282e66277a43070c4147c0c5f436758261acf37eb6f26f4a10129101880f5cb5ca6804b0b4d508ac60}
\pessHexLine{0ac9e36f392ad1b32d30c38affd161a3ae61d6c042e3798d87497ab042ad611d96e900bdc0831ab83095536da07af078a6a3b789f2a50ba2830147db80435d60f2483daf727d3be266ee24ada9aad72274751c48c0ac0c70c6157818208331fc19183c1c20a865f1099c174e5533408bd31a7fbab9bddfddfc0275462f45f002f02d95e858e031011ebc073b8791785843033b73a218f0342131a5109e891315}
\pessHexLine{3ae4b4ae9f99de4ea0b495d4d3e1b183afc40bd045f8356c3098889184ad31e104ee5963ae0061e4c0f4c7020c0c0f5ef1a73fa36c3b404426553093c7760f6f8a00ee334c1de83d7655304710ef858c811bbc0dbf7b72218fa1c44b215eb833aa0e88252250e9e09108a415df263b623bba1418024021725fd131819f690eb04cdbc0c32ad3b8c01a60277dc4f87e9e7fdec3ebd9704bcae70270856181b979}
\pessHexLine{4c4e7c14be50580f248ab8938c007dc5fca8ccc4132e29b02eb8dc9c4782df43a6ea1eaf0cb259185a02e284fd265724fc8b47dc861d2b4530ab9a03852559060a8689eac4ad400b375efbd8eac083c21de29c82d60e210de19abb36c0484112fc1744b8ae7a873bf1455400c0d0108b01da003c81385227f01e732bdbea0e992cfc33118c8c0a9cd267e38173b9cecefc0b2b1b303c101aa034be5a548c01c8}
\pessHexLine{1940634ecc220522a8d3f4fecf9d9c728b69077c8e9e35893bd0200fcc3dd3193c021fedd0e119b14f858144935e824ac38b6a0114d9749aa6f3fd6c37da6b78137c23394a318010b02e978cb4c02e00bde093a40acd819f00fd365f1b776a09e7950ca54c9941bb5f39587d522556269423b403ad636ee09b01d942659e8531e0ed30cdd423d7c54d21dfc4d47618147b5edf9e89806222c206b4904df188bc}
\pessHexLine{1551318069b6d424cc51d6067a14810d4197c0f9c09a24c2bc69a48621baf30a77ced0642f6d2e1188051602c094f97f241738e1a4a503c27619984ad800ef83396cc1ede15c99048d7f9713fa73672348029e849642e6eabd4c5191af02c193def2d00e2c01bc1a1e5cc0c902f8572d4d83b682f9d547970736eaf6fc1bb06694b03c61023a09e1d0c22a30211d86521be3f177cc116043d801c87acacc3fb5}
\pessHexLine{0893ae2790ed1195bf0c974a2cbeb098c8c7ed4e8d966dd089c8c64423a1549091076422fc828ecc17445f46e399cd201413ea40960abaa60120d831952be8b49b381d521f261f8f5415d1d132f03d7369742f7075d580d32ac0d69a98652cb271421b701b8dae0098d1e7f5ed4f52b8d298b4095ee4a8878cad1002fca6c45cad3c2be78be2e9394448c4acea1ad8677180ead110779f56b83ad1bcab6d58cd}
\pessHexLine{b1b98223001416627b5b5c359dabe1d1327183cb0798fd4a020b180712ef41b5d1ad9e3bcb23dab84ece2d8ead1db084e087171588e91ae3e31d5a47f04d1a441476e6305a310570c3d6b46940c540db197018b883ace7b4b2872b29b7637da25be93c4b00e80736898901322d99e1585cb08603284b173073058fa2800f230f77e45434fafbacb2036be042434508286015c9682731f324571f5d81a1901ed1}
\pessHexLine{8f33f1040c1436c7fd3d6e6f578052cc96118decc687ab121ebd3557707d653e26f462f40bc2bc04dfac0e03254405f4731834b8034d36084f8e506574f20085696cc187da08d1361f8676b8d1ca5c32cc0c664f18a661db049886900836e8b2c00ce5be65b5cae16fdcd903b90064b3695cd57e18e25e0da6bac3cc0796f485bb93f0201a030a660d6e011eade879c0dee00410e1e14d356906f893195b3ac6}
\pessHexLine{f4783c30bf6501a5f074098924e8178f888235c09a9b458c919299295e75fc089e286020bd93510089f02883d7d3d4ed61a768c16999756b99c3218cc15be468aaf54e711f291ac007690437343d8616deb470ef870b96d6ea304de9ea14e062ebdc61f0b2345b238fed00a10036f56eac4648ed30b38400d824a23ea0773180da190403ce5d8148705f679ad61f6e7801f4f6612a8d51e998e98e4b93c48906}
\pessHexLine{53d5820e816d8345e56613f71f03705660f6af54093111b01c5315e8d44ed5bbbaf7796b33104006d0cd03d60059005f28986247d00558025171bc131e5306f85099dae00525c695f9eb3024672676f2cff3f96f5bcbcbb40f4ccf5a42738014e83db8666b5230a0a5a96afcc4d55e180dfc1f30bac2e816040e502d07883c71f61eae210215eaca9c826e80c71c97b63b37f9059306b3e2d188349ca4f2cc92}
\pessHexLine{1f362a00e58cca0c1cb24e53bb036f008963e5d66e069000b2875f95c20fa72e4dec05bcdad760004160a702dd928de8dce9c1884b10d2324de58197554c1e5446823d912712dfbb46ec6dc1a9bae7d61d6c09c38870122b1c90467cf1866beab2eb26a6a97ddf169f763ab8b5e001f7e16622dca0e77641ee0ef8183c8ef88a4ba960288169d0f8c3c1b67d02192915bcd888897378b8017c4303d4b0149abb}
\pessHexLine{82dd26b0fb54003782cd997198680466020a4cce151ce65d015000ce04dbaf3ca33c55e7ce169a16098687b0884954b918d441ebc5b09f90d8af1eae36f2dc9c702a274108a28092ad2840b27984d501ac5ea7c55e1aa5010eb0a06d803080a700742e70e910ee385a2003c03a29659539669e8bcef0b88867360690108318e0c6d42db87eba87772c5c608b5cacc0d404af4992eb01c242794eb1e21b4a50cc}
\pessHexLine{0107d5680aa3075301d802f2515c451b993dc32ed39e36f0e01610b098f7257814167eb07b163ec809610b1e1e2e4f601633371fba44e2a14a9d19088a190b9c571fe78be521592da1f466e0444155618486b18c04ddf1283bfe8e48028aa3484780d7c1cd41983185b3c83af198cd1985e46f5b27198b54260e87329b0dcdf01c72b16032c5231e835cf1bc1f97fa79c68d07a22af19063ea8cc0dc3da3eb70}
\pessHexLine{3105902ac3bb6604c5e83033b5c83c9bcf2507e2d36413f179ed9c8a000d11d4078683fec6ff2d5e9dd1b7b300d64b065d4393f894647a8accc6b14a664fd46b013b2a193e3e1dacc70b0c1c8847c45b54a6428eb18c55fe7762e8d9ca7833e02b05341061b162fa714bd20396f3380c688e2746e6f1bacc732aa022c0015c7207db8fa98f41b995b6d525119b7c4bbcb232a043c0d806df62a9a0f2343e8213}
\pessHexLine{eb0070dd99cc4307e01b842ce6ef333f1134398c019e41db21c24a20bc4a293008895e04e3d702f009245b56b8361dc1f161789ad895b948c0415d79cd32139507d7d339855ba09f1bf9b66a6e8a0405745fe9b094979816052121338d04f0c20909625a235346d0eb405bb663c8e3d8b7618aec5937a6612b9cde32e07f5578e7c0a33c0804bd011c56c35455601b58a24ecd3b1618e0712b66d3d8adc31c47}
\pessHexLine{94e1efe9c87a62636101f49796a0d80a000dd3a47316c27f2aa64f21d4c1b78984d8aba384c392954b498579b2b18c70431e4edb5fdf4308552cabd1789882fbe55cd3e27a68e2e1ca023f6dd1690053206892a7088695282500429276239bd72bc4ff6ab1d84a418fc6012f64d08cc033ee1826d06cef2a0f8a70e7ae7549ee98c0ab89e9f091a0df98b20d83099ed5c7b47d6af3fbfdc1cbb562e63b2e9586}
\pessHexLine{ea00293c0f8e0484d6ce752d5387d3f4083d40ae0a64bc066eaa7551b9dc00467c5adfaa406dbb495b540dbe49d1aaaac5176558ae4c8de71f8aec51451ee89012205943822c80e409241b6011614195515d77cbd769379d8247e84c856129e178004ef1d87a0e42c8e241eb991709b2a46927603e308ee283a127693ccce38e6d87bc498bdfda6207fe3131093e30939600b023807b2d80428044b8db03040f}
\pessHexLine{df35ec1572634de65672015e64a115e3b43fe6b40e8ebe569b31daa02b11081633ad59c305f51a82836f740d1eda335f48b328812d81788419791994d71dff90958aef16e9a67cfc798be3aa62805933dd2fc62154a90136821896e4a387adb95e2d3173b02d022f68d15c6526376647054c3bad8beb499b2c065062b45aad6e46681ecbca1d83001e9031a733d97c6dd118c4b8069b2a0918a11acc524c898c}
\pessHexLine{6f3ead66d849dd09627c96755d02cb8f704119740e013914ae9d337950834437189d88da80bf2b61352663215450ea2840dfd7f5d32f9b752b98919430a42e333d0326b6d62661fac29a1c09118c4956800690fa3a742b3e5b1b9632f24dbbd3da7e9e7fdef92e3c570bd075c69f41a88af7e6f164c9d46cc5f58884381a00038285452118640f04d4a58ec2d89e4766deba4ce32627979b85e0483a9882591e}
\pessHexLine{e580f379222f7781267b61fd29c5c2202d3a2ec870e55abb9258016b64b01ed7fe76b687992ea6b9e8ce31271307599506881c74c35b2532f3a68b933c2b01238ff01659c087607200edc4910fdb830000f73c045880c73c004c8bb1e48cb895d290b30a9e9387e3e5a9c56681a1e00e01de22a60993d94438a76867b8603040883694907a0cca803000f21babba4778043f82a32dd081d01179720bfe085eb2}
\pessHexLine{07227e74e28832aad90b5aba870edc6949f53c0f8a248df8eb9ac6d804f860f4aec567eb0646c174e458acd71df0a66ba3fcd1dce6d5a4d8f17d016d73b8e1ee34a69c1c32c902b08a63c291e219557008061307de8d3f4baf25e2c3080ad2d1234c7f9953c341c4e7fa20e65b66f24fc237748360c29e026c02cc1011dc4c260f80ef241dba57acc1838086c162e9aa239a56e07337f1c2138f21fa61acba85}
\pessHexLine{578059e59630e2c264440c5b9b038fd708106ad8e4eec0a1cc22d0085d5ce91c57f3ead3edf5ac6f626f606037bd2705c0cecdfbd64c66d29d899cce9e0b32199e16b80930108040780828d0bde643ae673eeaa14cde16e055f4688043a0208e7bad985e3cc069a2131edf9283ebb0aedc98180027a2b94fea818fbb0214cf67d4fdbe7362806bafaef8dc99a8697942353249205a6e5332dd4e3291925b6a1d}
\pessHexLine{8a2bc8122b84880ea269c1f78f4d8da148e0dec10409aec353bb4e87ceba015055009902660873c07982b9f31cb00665005157b12a2018a688833679ddc6d5ec0f98354986385063cb841c5fd0a12ec3bec0991dac17889459b012d3c5db2127c23a2e06713131f832ae6d27400240c3144119b27680e69d650233abdb217e30dae3a380019267865fa74bce959b4f88700ac3e8fdb8aa1f7e4f652b333af354}
\pessHexLine{35c800577ae13f87bdb7e2103b8ce5ce318f441b70402027265515c67f3844960b5011a4765cd7def154f80c07de5323c83fab8059ad1d9035d0524ca00ed11959105758ff4633bb814c39a50cb247cc7814606c29dbcd6b021bf07018050c017ec281ee838e77468b4aa00420d804427103072bb067c48fc4d5014c4ddf7393795cd7dbed6d796f87e20215a6da842360467cc8e8527ae208ff0b5800a8eb84}
\pessHexLine{63a232620e4f9a26a7872c6d7734856a4bd57e120c885ded35f0305ba8269652658553453811f8500347694cc2ec6451a8865e8327847dd9ee405da1f6e4441c6ea3df4aa6054ae90d0cc773d79d597645c1aee1c505e2712ede33bb21ca8a21552befe22bcb040234b292dc3135dc0edb5343a21b1b2bfd2520bc20e0491149d0307895ac3c28e2814078608a8e04e80d94ce0d879a8108dbd1e5a175a9d0fd}
\pessHexLine{a36760d20410301c781b501fd753c5679502ce23e1a0f0ee19738233de338548447c7bd74eb09a83b4238af632069919201d17e94caea9274e8fc8ad94643357f82d987e5591eb33ddf1ac167026461034dcf1447839ad69cf9c52e3790d78b4e81ab812abee31c3c6713d91640b919de1c27155b2638202c720be82ed98045fecfc394507478b307da8c703380c25d032e81942934fc556967084db55185078}
\pessHexLine{f54047aea4c9e4c18605bf782ee19cc2dd80acb88fcc0c36894f046943a4008507f307d0cc700af01626d80c4e19e8e715e087b5302d59bae7a9a7d3daf6d3f5025c20289c1199fbf342e0eb3a09a2178945609caf12cc28e5aebc118d79d1150e3fba55659ea309ba6b4d7fbddfce98034a66a556f25cc3c57411140b67c0e93595542a3d5ad6708811d4180000538273966f8030060a7844cfd58cdee1c047}
\pessHexLine{c06204faaab160d0503e24b3c08685e148204bf83ce06ba64848589c3021c3f64c8301a79299c8744c11d7990e532bd147b022e51ca79d309d89865e800231ad4c28c123d722e88eb011b2ce8a9cc022629761af549f5274000203cfcb3b7412e63bc8af674122ccb355a68a6d26b50138e5c0438f5ceda9f05388d601644cf5a36703df2f526df3de37219e093d9c3d980616efc9622ef074ca469e23501803}
\pessHexLine{6e2025eb009313623a9c6bed1ae1824b86ede839bdf78bfb9b9296adeeb93d505c748fe38609202b407e76c03ea917c3ea51206da655d2840eba56148fe6c2dd752e0e95ce53750faaf6122637d18fc7d678380c7d55221480c3559632842fd315389687db09fb59340a91752816da2297a7e999dc5efb8f6b2c5ba7e311eb8425d50dac7aa8152be21866b1038b336d12181304d4c17a7d1e2afa319302d3c0}
\pessHexLine{c0a56f3616ffdc1637edfadd50f7f9f5f5fc6ea776468c9547eae1ddb2950ebdc5645925c0d5405e986e0702282aebc5da1019f500bfe0daad84ef759b04d30d55dafb08b8f810c19941233422a30b826700124fc0a17dcf62cd9e27ceb8ce5314b70d11453a975ad47070ed41c1db1faeaede2ee6f3fecf474e05f74c6609b330f0492a26961f848980db2232b0e049afce6480e5c04d60f86880b8d2b9cc16}
\pessHexLine{98b8d80f95fc38cbdbc57bb98c053f5fadcaae6420b5d69c070a863d580992a9e10bf091609c2c29a2f1055c0dc053847169532c73a360bff21b20ad66221af3dc5be029e704b483c147cb1eacc172850b66cd1a82985e4cc5294cf50005933ef647a47d7f7bb75cb4f4e99fa9ea9f5ffdf4af9b72e8db458fc410501c5047ee181fb8240e3c1ca1af00c33c830bd6d2e0b010b55bc65fbd963dc397c267e693}
\pessHexLine{baf61636aa2941141f64a9187a1b83e7f99281403269a3229cc009032c8850e9d46048b04ffc17940314299ed0f350eae3d86921326f89f8c5aa0409789a878c6350ba88c82f01ecf54c0d407c3581c8d034118cad89058153da648beea9245159deb3d471da896ab01a5071cb324e70d1089602d1c6186613037b676651aac0840e53a5561960bb645b78c242c18236052cf6d4dd7cb86eebdb791f2e0fd9a4}
\pessHexLine{74b0824a63f2a7d0f002f8cad2a18afb8b703c19800a02497212c2cfc68410c8623b0d7442065d8f6bfc6e76f3a72f7931abdfb192db4dddf6d706eec4724ac34d0354670c50af528a5a15c90bcf8218c93a108ecb99cc5f06966011715099304ddde1668e640a83e08104b0ffc01a4b86d5f0bc07557644df18e1c64a5da08aacc414c84b43eb51772b5c9767f41e2a343c5613591814ff2fa9c282ee3d38a7}
\pessHexLine{e03a8045e01d41c6a0b64bd0e98460123190bac084d0abb1f5330aaf5a5a948fdb7b3a986d60cd98e9c4c51eec93c7e724b898e1664f933e796005804df82cf00ea122a23d7d02d7314e6a7bc8a15ce5e46ce6a9e77149308a6658511008085f636317e0baacb70402184467aa2da62d20798e436a63765ca5109b6d88037ddc85d8cfffc9b90dfb1c0dff3f84cc855f96bc48c0ab4d0b96f82723f4152889d5}
\pessHexLine{ed5977b8b3da230b32f5d4dba8b2ed32672182920327060c58e0693253580abc9bc8946501a7059001b2e663031062263af37e6562c943789d30aae82d7a91d7456d999ec204e13a3c9c7082ebccf0eccc1e7381a72d802ec0ab197f0d4f905b668a9550ad4698265cdf04fc71758753339086c2c9834e00a770df9e971148c42253e19141aea53620c0407ef09a3c0293ccb0c98bd9eb11e34eea45087dd0b6}
\pessHexLine{c7e430319d641175a056d24580737c11ec8da7143005ab539ad5f1810b452453e51e21d85797dc9ddc6486efa99ccfa9e035ffd8ca65822f012a64fea28475e14b0be201581d41a7ed9567d1583b4906cf6d031807e0a3e5c9dadc983f17c6952148cc760eb858ee36c325b6c102d14d05814f2b0fe3c0fc8c19d02445f832440884ac2c65036dd13c32ef9d8b2782d27047c54e2d4301a2cb122b603a895458}
\pessHexLine{29eec4817e03e56ab0d3a219e480a1b362c929912a6bff7b93a10cb3f584153cde28335c115e96af3fce675ba93c024cad7235b8db213258f82b2e831a0936cc2f47e3822574690e600c70eb8105911bcf98ba3051e9dbf9ddf27631df59292c308cd681e43ceb40818001b28426018422d7df19365899461b207fa98cf6a07f09580fa40fe429f8b39ae743aaf676cdd894056b6d491eced0dc80075a15dd27}
\pessHexLine{742d193fac5fb00cbe6d0096ac9de2bc0f74ae18d3ac744f67552eda6331876dad80273033781dc0261b13e09275b259ebb8e20577d6335e814515424fbcb822c2d9e4c822785a853a45ebfce66ea872b78d6c98558c9867b80f836163552a591ab329019ad0c988cac3d29f07a082a7852956cd7a82b970dd3289097abf4fcbb4550600ae2b6a1b597d98b50e8d65fd7990aac6b329606f9e69f8f8037c84c9}
\pessHexLine{14c0418a4747603149aa7c4edf97723d2b07a7860d4f5f7b00765178243a210ec22798c04c4d69784544b7451adb0b189a45c886b38527b42c12923767354e28fdbedd95c5ec96fd3a148ebdddae935b79690566b0482c0ec0e34d2677dd03980fdc1e264dcbcc22356070ba96083ec7a4f8217b95cc499ed1fd90afba53be82672930490727aa43d506b86d309306aa8fae06a3d124365ce38a4cc708402516}
\pessHexLine{eed8c383357346e56ac5e7e0506160e93df83f10bc8aef65966a27580c98c0c1284630cd220b3c392253679d64ee3f75845910b6d8cf69e5bd437be9aa00fa506aa4e886b80d44c285216bab416faaa10302006db1704561919ecc3456eb311c5c534cfa8cca15c33d6a3689c77f806704bd60e8acba2a78bb444e4400b66920860e8203f705ebed984ca01f3cafca3c476dea24cd075d0c638cc3ea5363afb2}
\pessHexLine{8c1862365cbc2dd5f2e0b6e04e2a13e755006954bc17a062ae37562f6fb28b495a0fa77054aebb140a0fb687c6b20f4599cef3b001b8dc9bcabc1d588bcebcab440e5c36317b58c09211d0cfa8fd65515737593e9a6b67513938f76487422e5619de80e258753573b32f9be1829b6a62b59ef5747b0bbca82959bea239af6f0029fb5e02130741d5b368adb4b615d06c10cb9222a8bc750ae387796403fe6e33}
\pessHexLine{a376b1dde658248fd11870bf336a0f47b319051a3e1c1765d104013b8dbca8c431db49e60034cd3b6d4aab74805cb141ec052c2a197623c2197d0f154dd3f511ae6e5936170e01600e1ea82b12d8c2aa2cb2f2d4382b37e00b81067964165dd031d16056e0f588bed19c345634ffdd6cf9c3a7dc76d769b3042bd70063407956729b1720525ac03f2b98b7a253c0c0655dc14f9241e4c5e46e98d6f00eccce3e}
\pessHexLine{e581e7b0ef5961a1eef5605e61de6d1d8e0032b252330916013ad72815282c8896e0d94316aee09d0db503cd6260e1248018581daf81cbc454cf2aa5b6dda46716d1e4951cf0a9f0c2300760963c640658d7e0dd592288e51a7d8d95e9ce026c89170d308f5f9b782abcad00127a76b8777c6b5902dd672bb0746c91d701054079d17b33518661231ddea6c17c87bdc80e84c6ca0769a84e08a296c6b511bbaf}
\pessHexLine{eb786d6528f0d85a676d67de0d0654996a3236b38823bc42e64d0a52422b57fe0d0bffe21d25cbe5f174463ef37df3df77bf4f0cb747b19e5bebccc8179949da5c12f5cc2c056b2aac9207e707b6d223a626eb23b1ee9b627a8e1bd7b6570715c412f32322269908af854e0284c6bc77e047f8bec2fd5bd6dbe9acbfcb6424105c4707d178f9861ad5756471919c54f0b2ae6a0adcb98a4eb85cba602690ea82}
\pessHexLine{672c114dabe36a7b418f236c01042b254a3620d87554df162ad8d99fce8003966e55700936c39e5de48d07ce55a1b859c2db8252ebc5f3ec506309740c353e11eea66da5391d57fa90d0bdc7fa7c77982a3cbe4afeaf40c90c6b3fb1d609b88c02b2847bcf30770b140480063ec3fce856f15ee8fe32aa74b50e321c0edc2cba04f495142c092e8ba8603fce9a2e15cccdf32a0fc05d4344299856a88c42a016}
\pessHexLine{2c310a7a4670e027283c42a7590f978717005779ef11406ef24c9380fd7780c002f6d515ccc669217a147938510f78a9876a9353be726fb5270046bb55214489ee6a21c26306cb25338fc02bd400ff5c4a9df98c9e6795f1995c75ea81f07254e3c38acf61967e6a43a1d1cae2313af4caaa81f0e76008bc50898bfdac7fd87d182a90d65ea22c16d18524dfabde47d5be5db43505dc8e1e182840f85c404fe0}
\pessHexLine{d123dae13d072c9ad2d0bd1e33b802aa170feb2106154c4f34b6c251242e998cdbe6bbd9878fcb9d6a9668ddb356596c95797e307301dfa5ba729ac5621cc16be1613d5effc38a89a12874b10695003e29e356b21ac4c36e45f467899a6479445197ce252df8083f5c5966a18e25154247bff23096f34101c503614b5bf95731aa7495d57b80028246ccb10951195fc0b2843dab2a2d334999f3cee2b1bc2cb1}
\pessHexLine{0b99b55a5d65e21d4f160813047cd2599ddbcb6aadc33f270d3be7e6032b0a7bad188a07b3c7bfb0c443b6dcff0ccd732b2800db46d7b9d4a5cf38f3e34b6b407095cb9b3137fa1556b563fd532001dee517c10ae1da05807bef3cda2e591104b1dbc8d04c9367e2e399e5b581ccf30a2c8c1dbb974024f016361f95899d77b574e6ab19b0afc055955a8d298056887939297556f79e3710ac71ef040008a20a}
\pessHexLine{c04e02abedcc9845dc479441281549b1480ddc2b823140092ff8600934dbbbf2e5acbed59daf1b4ed07a0a00e3f06c96d540800360a4e0aca1bac02393431dd9029387210a38637805a730ba11d1d59e04748bf6b811b39de0ac7d04ca172c615659281a7f97c23756ab492c0707fccd3a163547964c043ee1a16816c61230607992450fab22f7374b389b43da035ce35387e7e24d62ca15c45e561e813360a7}
\pessHexLine{198bce33807bf8f6ae23301897333395c6c07d6d755ae70f752b35a3f21e40ccc9e1022eee780896aae61a13201d4b81c1a9e42099c2a6e0c0f3b0c8ae586c19d327b97e5acd5ed2498763e66e9b762ddb086e583ac069066e845d68bc014038482459108b3a039888dc40f3b26349292bce293a4a941dd0194b62f1ce90880e035ec3bbc38d57606258824c360e679124280f9c8089a602cb193da426a5784e}
\pessHexLine{e9df6e667dbed8aacfcfdaf59ef97c1e83473fd21aba2ba4c65a4d80ae2e39a662b6dee015f07de0553ca88190c67cf59179f9362df64a1157ee6002e476004ef0389e8a603a7ff59ab5d1bb70f0adcc4f361970c4b234716e2c4119ad40cfaa3841d7eb8fdba5fd2aa2016feac8ac009a23b3660164941becdc7ade76806f627d7487c061597f954594f0fbea769b090aaf96ed76eb0a0c801849fcee13dc63}
\pessHexLine{f011e085c846c73a14ac8039e7e240f25567344474f4e0fd9655eb205847f42de6f59e38752fdb35983eec4660c22556de512a0d25a93b33b31a0f5ab1fcb87682b794e2bf256456d7e70e8c96428fd8dc83873e8cbce0450844f0999aabf3f095bc80a67ba90c4893e3092f107e804960718e20cbf10153f2f6191e36afedbccebd63a3183266f0729ef39619cffd555b9970e310e894d72c25ab9910e825a6}
\pessHexLine{2d2bbe624a21a0acaaf99c0c4bbc1ab86ed797de46fe95a83f3a0f9f521aa0272fc64a2066a0669165a02d2b01b1944c05620a9a09cc30d4c4be9039ba119d18bf57f7cbf9a7b4dc8133d1c5552a0fc26ad6401a86593e09bc3b86520241a405e9978d77a3c231d408471e44e2456da7c3d14a1f98f0ab5a673b69012c4c4580024f8928d0246fd8844f616a45846b891e201cf029c18f5a039d3696ce6b340c}
\pessHexLine{0172f4f9acc6ef00c1b7fc36c91a30b00996954dbca9b9199e15cf95f7f6450f6f90b98540f7ee7812888badac139b5245bffbb3fa76b9b0425baec0c63d0f0701d98094f2f2c226c5707710af01619d77017608d8564083731160719d1769257b46ddfcf7ad2b28d166c9dd67e6211a8d082f9211acfd0356dc5876d00a59135012a87275957b23ac25aa78a16d2d6735bdbabddd4906a8709470913920f069}
\pessHexLine{e7017a310510e4e0a20dc80c1c3aef1950cc35ef2c10c7a2ba885822b348718be3fa76ac40e16963ad074d31880aa669a61d58de3ea2319418ad024c2f99076741d778552dafcee0850a00dea763ed5ad5b0f9b0957359bb7300ef1e0c3f156e0b6a6efe7395260662401e85f5bc969bbb932ceb245960948536a5af625cd9f7b30fdb1574873bdb31b9383124b083ec2505deaa03a842f284581822b9ae0569}
\pessHexLine{c83c2ac0a29896050559f4a58e2b3bf0d32c38099c5c7947db50eed46bd663649a1882444f3ac7c67aef3d0fc5905be68d5ac5f0baaba6a431e3ea1e5668f72c4ec48c68e68d47f4f48d7757326137f152cea0144b0f71ad08edb37619572f0be1610169f38555abc7959202b6ddf36eb2826d8954f570d9451381fbe49ad95dacf01575677e350829639da9bd03e2c2c435cfb76098cb99e9f2101d361e4568}
\pessHexLine{894930a4e84bdf544a49269ea637c3d5d8801419708319314cebcabc084bf16475d09dc772cf74eadf1b89eed6c16d84ea5eca80f252211a13e09c80f5044e3db2f25ce1ea6c951832fa50b8d0061c631cfe1a00394ea85bedc0ede5e9ea24f0aa08df1e10191334f21e129e6bf3bcecad56c57b9101a5984ad9e04ba3e54603b06f960aecb48fe97ad7ea1ee864397f56d16cc38d272ccb863f79fd83882cfb}
\pessHexLine{0d4b4774f399d404962201d378c218763894f953625cdbd198ae80c22c0be5d279b0186341ec060e033ee181ed1810124ae284955c9300dd061e152ec1990f79abc755ae0e203d10a2ed0ba24ae25a12af63e17e706011982189086496373449ae5e301fd11478d4ca5bc0bb1e6a770288b2b4e7447d47d62986ebc840a559728bf70a2609868416d1b7f025607abc572119c3b4153807262567586d86096a1b}
\pessHexLine{fd44c56f3f7e197631b60e4fb0500bab5a96da79c9722d52d60a408380081c018be7ba21dc013804cc33c2fd74cc2b567e267d99a87777399ff5ad10bf1bdebb23464830a72040f1b8d2235d2162032cd69925a5024bf90625329d8d614e8b555394ee781cae6c33e2b052aaefacb08369c4e36a8814c02f8018c46f2224182acb0fb06c56c65443fc4842aa3049e16e986a9e87b16421e46472585191c6c17a}
\pessHexLine{62ad2a30eeda9c06822133d4204c0a7328312308d00211a74e5179029456de1b59397178ba55a1492d9200e566f9039e6846848e9a4bd419ac1464113105de27c06718de6e354d352facd9aae66402403ea283238d8fb09f6a002b802f60b6ac62948653838c2c9d65cb113e007b52b7ba094083692aefe070b794b24473607d70c5c3252580aac1d1712d186132b22e022f2d425c013b0435064104b4691855}
\pessHexLine{de9fa4f5a4effce1a6be9fffb005ab0c2b2954a6ed1401df9a49b909ba2b33960d21007d83e64d4d9917920e1708471e0d4ebc487dd2b81ea9e1c24ad62171bd1dac8db7f20d57782320b2b4227c5654dcd5ebccd94d19a18c2700130fa5d053bb49fdbb97451d415193e28d24c004cc611d4a0d8322f3e61fd32af3da78870d970258e5ce70e144b50272c93cf5491ffae37cf1396ded833536cfc22cccc1b3}
\pessHexLine{99f7c865c1bb8f2b113e2042005cc0c4a998ca5c9703377578c10eb039dcab3749e7fdf55689ace441b35955883752016cb1b62abc9ccf11744a8233765e8c5557de1e0e38f2baa85a78611117a9a728dc5e7063de36baaffac63cdfc8d38aac089574e39971d6320ec5475e4a0cf0c15299208aab5b97c12b4598e4e6dfcc7edfb971735836046f441093ba280388c0a2f8780b5e999e3deff11d2a70812f58}
\pessHexLine{186f73968cd279801783703445e7dbb4489fda727bfe0c8b0cded303218c3823109b11b992482c76d4017233e8316bd920d6817e792059de28cd332c2dab3249ede3bec68e03d49677536b907e0d42cc941fb013188e71089f9ed7200d35b7556915f88e4529d0b711c134c0452735c93110d71eda29381bef7306040319864bd5bc11201516fc96c9e1ab59b83d0be134989642c88149f3bc5064ad25afcc54}
\pessHexLine{cdbf209e6ed78001d01392981c88c8f2fef3acb8f620a1de33e31c53c848deca0262c1bc4cd07711f0af7e95203b55ed16cc8509a664a31b56be31830c4fcd824948c59437e00638258433def8ac33746b653b93387b67f27d9d34abdeb5ff6c65ef6ae1c035079f2d4b80782e2495cec2d9a076d65680b15cb8170272e6c500080163bce50253e6a51553b4aece8e1d195bdb817415822a775059c50ba6e31c}
\pessHexLine{2b4d005d63e081a59ced16bd0d7cc3e549917be62588c522e6a9c9bab7113e3c3dcbb5988ed0c26b59b822c075c2c45ce958346829a035e019483b2b272300f3da6b43448c8198e4a058e767ebd43fcbfa18d26ac7fb50792300dcb9646904c17bbf7c0b4308972a335353830fc043768d8e11f897490ab7ef64d781a56924e0038825da065167ae81e3adab91d7c930070bb13404de209041d46cf1615872ca}
\pessHexLine{2c6c37a2701bd9d7e03a70c8701526cb9c387c94a86538a90742c3ed9458730a4659600958276fdc0678888af7dde936a266bd59be73071c00a783e713c67a844a3b94b305cc8d8e87a8a01ff832aa98057b1a91863bdccac23715bc4f35a32e684bdde1fe18ec8f571d24a8a283672dd8044608070c8369e0d5f0455c9c744c63d6aeb36013c6127c9497b89f4a17dcd27ba49497ea89590840cc06903299d6}
\pessHexLine{4ab1d9f2c2181f0cf454def40548c063d72d81c1476e236bfc6a450ce7556e5fe7626a86cba998285cadcb20f785b7f5c9d2f093802f700cda294204289a640eb185992640e1c29f577675bbcd54086459f389db8a0620c071cd1a780371a4c09d3ba67359406c3f14f1e3ae2b3c3fc8e7706c3be7b178bd3ea2fa7a3edbba879b17cd72f786177a59189c33bc221bb192595c4098a903114410af9e320f8803}
\pessHexLine{1d0d3b243cc00337af47f4ad0a6cedaad33c369662068acd34e801d5f192328d300c7f571197104f0c33b23d3314869b57a48a1d0ccde531757fff38bf6ebbab84392024590066c14b76b846683c86b173a5107f8ae1c81c0bff80f22bc9d37351404c3526d7c65316381011ae23efa6c73866fc049612693c0a40fa2554e17d4315b3a5f1c859a84a19704afc0fdf5ab2aceb6379cb122f8c3fa36d27b3a1c0}
\pessHexLine{116bdebf197a4210cac325652c5dafba305ec3e29944cbe9070c921c90115c33cf3e7329519fe40483aead9cefadbe2c91b5c5794ba5efbc5684b77ccbc88d482b78c6913b1cd1f3bef1e4587751ac6ba5691676af428d693c7eb60cb8a8b20e1a0bd7f55495630e41e5e166bc0b3055518a569f426f20baf85c0d369db902dbf098d293351e395e06926e48d800244ae5fa5231a019406dc610a87223224b9e}
\pessHexLine{beec0d9420d6c0cca3e0812d0981ea79d547fc2870060887b2ccaa2ebc9f9dfbb9a25b0550ce8b923d30966011c30070c952a59abe0c589bd13a9af33af7120d78410e3e94d7afd6045be325ca954b20084fa2614eb21229cc3412d43a44e13e5c2821a5d53c0be2c714ae722a76d37209172cb71e7c0345cd0dd11b7c8f25cf4d91c109d6feb499d715980c1f2178116555454b09ae0bc8774edf55fb946e96}
\pessHexLine{b3b2358c00843c45c7126989e508a5c0a7ea9478f09be75bc011c0e15855d5004a8092b0cc2413c27d2feed431a58dc6dd4c0a82a315ab292a31619e3b8b96a50f316895c7a6b9856659a1032087bbae0ace821b5cbcf7b89cd0b62aecf32326cbce35d8c02c5056794355c0ac18ea0273d3961ba8dceee14e074b4b599e81118930552ae159b5ae89e0c67461dcfa6c0bea23825bdeba689ce4f9f2e8808623}
\pessHexLine{b3fd4bf3accd851ead9d6994acda01140853cdff7f6d6fb6a459721c69def75340783f92be2f9720489018a2c86225d0ddd22d23105f51d11295519395896546fadd47bf13b9fcf1c71e910390052097703fe7b89ba9ba9ba962088b4b9ee2cf3dfbf0ae36003186985ce0a44f617aa36d5a8356bb48239a039dd258da0e1ae61fc0e18e96e00c41e4a3b5f2f848fae7d7d1707e139cd6ced23e57d2e6ac680c}
\pessHexLine{d4b11a35f753b8a653fbb6cd0cf4460abe05acc76ce018289947476389dc01ea73b514830fcec447a5585240cc608cb1b100b014c6681a9c64db69b8eb5d710bd66c410b7b5f6fe7d9b0e77b0f0d7edc9a94ddb802eb6389ae44d7b8879eb89e201ea7577fdc2459a1d19e4b6dec3e0a47eebba93e063d37ecb4861a7be5efa14c6b21a6816bcea69d58952ab405c6509c3ee4ab0f3b5bee3d5ccf226d36f687}
\pessHexLine{bee19722ad3b8c5ec57b2b870b1a4c9f0ed7014afc303940be4494730e6d6b4a638ba076abc880a44d8ddac6f0e99e51af77ddb98c0d4d3d689823db96283b9f7bbb512a369add222fdc7187cb389e858811a4429941f12572a7fbe058fffc9776f9f1661710ddd5540b046b6968b6c13b04f27d459fac1fa21bda8fcc0a488ab65210e229ce6938adb37b00e8bfacab9fd687f717e38e11854b2272794af169}
\pessHexLine{0bb0e88b69a13a6a2269a35d0ec33ac18c610e99ef168543d75a7e978879e83d6ff35fdb2f3f7ea741df9d5adf09b3776d5dc45c8be2177566a022e1d1651cc9c620db1c11e3cb0a624a4246e9477bc1ec9cefeb99fd94ddefbaf5184a29ae540ae96904d75369b9669a4fbad29b5e24f70018c681f60d869a0dedb43d4465944ecc2303dec4f2f4a2197d9146677551b0defa22a9c38114f33b6edd5a3b2337}
\pessHexLine{bb2d3a66c255210889a2888f75f843837d6d1cbbf58cf8c22ca7afe1acc0d8757562c7ca2b5a41b452f43db53137874f312aff36246e1115f2ca85febe86d9eb61ef88678b88a1bce96742427c2a5421c87d787b72ef5afb28422e68b0ae32963e297548715161b8ef2b23fe8c58f0f1fc70aa0c5fb4c08d0213a7dc9691e857124608a81fe56c5c71da887ad4a5ec5a3832c6275b113c8ae6d4fbce167f273c}
\pessHexLine{75794bc28793a3226a9530d0d5a30d8ef1b52e8416149011e266d92b8f7bd8d0149ee77e2c64a58b7862a27036d4b5b2c797a38993ab55ef0ce597cb1e86f0387e50c2a35c1ae9e6e16ac3927d8d407e329cb1219aa5a8e29bde87797038aa986e2bfad0792f56a9785cdcc04d322163253224e429aa17b4ffdc71028fc7d0618a31d18e533cd712be2fb27ceeb67bb0976054bd5844f085ea1be60fdccff31a}
\pessHexLine{a9e0a39e519b5e8335bab56cb605d511aa7cb3599496998787bea37e315a63702b3422ca14d38e6470e0c37dae9a59cb1c5874775fcad6b71b2e0d6561234edc4895f7f5525e0f786d257dbb9360d3ab5830c2121b5a1861a3eaecf5c03d448126c51496950f9c538be520242758dce855d6e27d70c8ab9f4e0b0a95c96bedd97b81f7dd2c5a7aca3801595181b7a9cc378db08d16a98b4a18f836697d558c05}
\pessHexLine{050deebbc6b81e0a51bfd303429aebf179146bdf292a0a5701682da2258824e6ec7aedf4290c851fafdf5e2e6ec56f7a9d494fd13f34d6b542ccb5fed48d502a6a2eec875e167d767a39429771ea4b39a3ff2ad642c58cd8b6c81900444106052ace9e47b1277e54770d7a0cf78f577f3b1739a0e6187a29d01b39c4a24fc328482b2c642fda954466a6428d2f94e1208e3ab8a5a35b43e0f4c1e7fcdcd3b74e}
\pessHexLine{3c13ba7ede466d590991a2412e9f45f01a6e50d8a7092479139de29ce31896f5e38c00acc720ee9ecb8bdfeb6dfea1f5cbbbeada31449954d497d66aee5aef9392fdda0e0bcd81155dc4912be2bf21202ff6ed625f87d65bcdf7d0311470d6b5bdc6f13a4f8ac30cee4f1d414685121cdbb801b788225b910a3d95d52f8485f5abf0238a4d751c761582e4f77d400cb3efd1a840c96741a23bcac8dae7e8a3b5}
\pessHexLine{4e33c6b234e9ed6b2cacf777c8539a393a771693fbcd7c1ff9fb0e20fa439b2732c6917dabe8e915c9d6e0c2974adda5874414cf6c2ea81d489f721b4534837a8b9d1de359719dfad8408776c409a62813a36ca16b6dec91937899c87201b16c8106a17cbdbfb12752b66b65e3bdd251361165873eef092a9f05c9affe76db5d2f70f1d96c153443cf44b15a585d79097df25129311ddc7871846d117350a045}
\pessHexLine{998d5a6d51aaf5e0809f7b69ce07adae2e912d6cb5dc2e822b1c716af353350c9b980995cd5266c34a2d23cb6b6d19b3cec3303c3f38e8a79ae5b757977f39c9f65a6f45d91719a1a8219d42a3081f85ad504b270837a67092e1883b188ac416c7c9650f9f43b6f79cf95c07b46b31953b905ac948e6094dac2eec5b3b15227a714862a6a5885e72a6df4c794a5f4fa8103bbc8035fb9aaede77397b3ae61dd7}
\pessHexLine{a4c31ffa45d80871942488ab2f7b74d43aeb94d5e1f5161536e753db18c04f67e9ab895c970cfbd0a09f65474e4f0edb160cc5cd47d940b9c2632018e8cfc6b4be195f7ceaa2684835359a2136cee15681ae9b434ff009e3ddb6a8f0d81e12bd2db158446f09aacdc35a41f34998c3a13614878f5d983134219fc4c5b0d06abcef30edf39827c21fa7ce4c5c9015f634ac455b9d8424caae3c4437cd58d032c5}
\pessHexLine{d0daa8c32355737152738d084e3e36e2edc5c316509414feb49bb210b39d1969b616c216bf5182a78e789b3e38a49dc8c877d16f9f5743aaf3d167bc03d0081c0611067dc8b23cd25b9807fbacd8da71f7b279d715bbbea95ead960c977853df101f39aea11f1bf166caef48cc294d082f69ffe9ff76d0f7d4f351bc191cfa895c7ba4d885046ae4771407518f5540d4b67c6cb4730fa8ba145cf4660458289e}
\pessHexLine{d7565875d2ad609b9f46997d1cb740e850d06db3ec4e6ca38ee1441ce6c1e16e541cfe72da823915cdb1ae32969b1501eece218f43bc7bd0961d06777906f99434372f192fc53ebac0f1838be6b797edcf7f687fbed951ab8d073f6a7830ae3427c670936e0288b5f89447da7cd14b37b42937be5a3e2d711e71b8edd3837bf15f455d7eba515b23862d9456f1b9c6ad1e39fdb2714e73879253aa53e89a6b9d}
\pessHexLine{a2581b92c7ce6cebf34d70727f30d0fceedd5c7f3bef198ada6315b98930e85ec92ba7d014573d7a9b224a5c22080a5b3da213c4f2c81608416eaa74bb49e3e1010f1e757b1b72fc51960845715edc22d3b833c45250aeccb81c09a5d164d26878c789376f28469f1478e6f9e0a0d760f1da26e464d92c4153af2f531474e88cc20d6204bd312c92714d45882055019320022558224ab085f3344301bafb30c0}
\pessHexLine{e99037a47e28c1143f0e5cae70175890494a0815ba8ac224e2f1bbe803ae4eb574e2358b370daddc4d97c31386bba13aac9f37ecd1ec34295df618bbf988a797404d6c5641131788d9cc28e0632ba491705aa0febd78fff878b7bfe24457b9478591a0b5806f716731996bc114a1003dbec28f425b83df4f140f0d6a9ee86ad48777ff6711985be1d4c21450a1e26454f842a89f13e8aa845fa33e60c3149784}
\pessHexLine{2f54d362153219616b48dbe9bdd90f8d798dc3efa8faa5d5528c0673ebb5b06676bcb3225cb7b54b0cbdcb73676c8aeb4add0ad7696d592e1ae374be3c3ee6b922a5722a2aa11c94520cca698ae2c12cb462695d5ddf248e305dc044073ba4a6b010c6b5256df18f8f7807b7f13e4d2188a0a75bd8e604e5bb4a1f5ae95abe68e1e6ddfce8dca4538b952a12d3da234ae0b199c7c77cfbe1467fb2b7a821693d}
\pessHexLine{2cceb905f1b12347c6462f167ddf5c9a0b88d86ac868c5b94401a2d07a8d8718cb43e3fd3b0a1017e3b6111d87e6be1eea2e08c97941c45d5a5798e30e34e7a20fbdb61bc74ba82d89c136fa381401851be653c6bcd9d6b0d0dcc23448496858af4fe7b494a80a9d04f5d4f4ac0553e684dc2607018a6f9d5ac9d0dabdd278d7231e69ea5f4edfe9a1c2cb818d80615514a1606e26455bd11ed1ffb26bb6e8ec}
\pessHexLine{36501cf42dd2b3c9e994c8ab370fa6aa2f9510a7305519ceea35a23f951047114e13381c651c323e9da6b48e297527d26db15478379a02310af798278c77eb48c3e8cd693db6ca05270ad6db0b878b00a00ba0488b32b9821d284481dba329ae9cace11408d71306bc5904efbb287056a4d4f77080999a6818ae3976d7b44c043592e26d4f4a4c2b528d49d102d52cfcf7f02060bcbe5bfe61edcbb3fa39a508}
\pessHexLine{642f456da23e9b665e4c165a54f42954212d1c91c4a0926d0049ee4d0450a641bb89fcf66090fb7c70733bcc75834847d97a5fdd6319a7ddedcaa0c1cf72a0d9164ad985869f5d04ceb57ec4e0c7e1b721609e9f32eacdaf3912765988b0cd1ab4370bf71856bf9a9497849997737aba92486e0ed5f7a228886f23ed10f56156753de24d991b8e7d7a082ea22781a79662c126686e2ff0ab071761d6ab8e1ec1}
\pessHexLine{3233971eb06b193bfd1563dc6c8f8e7707e150a64379da2a807002b453c8ae60db3497d14a11e937c23b34c915dc793259b91e02e74a1ff5c1dcf13fd6fbabbb564fe0271fc5cfc1e965d186a287ea766a04979cd08d70e4da7362f29b0f21c09edd045c2e7b6fc811686c9717ffcf9a5f6ec1bea60e0e32958c94ee11b270de1d87a4fbb049db01db8f22786ab4179b023035d924e740631ad1fd9e11af03ea}
\pessHexLine{a1dc7c764e85354599c868ad9a9d5028624fb523e1aa71b5594037ad1a54e0369a53282876bc76ede104f1f880a75a1645945b58bfcd42c150415330a4045fe464da887ad320dd73689415288e07acf244dc4d0ea93c3cd6175d921b7155db20d136692a08a23b2d04f1b640c413bd2a51881d2f1df6a4b2fe61192c36300ccd0469fa87c7fccde5c5cf3f9f1e4e7363ad9f52b887d157a175cb28d21911b64e}
\pessHexLine{2bba99b3f62c1e3b3d26039b9438f05e728e9a8ffaf0685f15c3bea60d7f48cd4ee6ae9fe34bd37816cfd041bd9e522f71007d99801744d54251c013aff39e92d2f4e080fff1f312f69f672b46694f3fbbd530b93a15632a3e8a8b070ae8a858520cb5bd80766c0a44248b4546879d144e401f1cf287abab93fb59ca6776a4f0c88c297886f350134bcdb4771791824e3e6ad12066a367767ad5f6287417f3d1}
\pessHexLine{f80f0e755b754d3f3d08e6eb0d9aad802c6eac102958d83bbe514a559c5859c76114f75e587ca344c3753117fbfb91e18e9c781b2d0a8c21588c0f4ec3455ca1858a97ad65280419ddd01670423e0d77e4a88d323598b5c8154541a28777e05bfde3642c843329a94a897b61431354d1d211d6e9042fc5f3a2d72d9625ace80f49f18437b2c6ee0484479ef0fffed8de2fbee0c97171a5a56e516d95d2e0b529}
\pessHexLine{681b6df1150b8d348ae81cc661a28db395c32004b5abc4c9447d64bc6b83d8af3990bb899023376ca66903687fa3001bf0d14e2378c556b294a09b78392605142b89a2167a43ea3db1f390b46897479ff4cd567a25eb124d6b8afb5be9e8b0209b49c355aff41760900ea340e7d66ab49c67db040aa690ded45fbd27071e75ce142b9c5ce4a1d5a9c49d3ccdf836d37f6ab253028a588114a586c4bff16514ae}
\pessHexLine{d7ca48411060a3b5a617fec83837ad3953c4e1d34cf1bfc54541af42dc08fbba8d69a612b9be4c146d09e237c309ad6aa791047b9af53ebd852f63fdfee2343497a39cde4fbc297079777a16aa58f4df8688b013ae27429bb6946ca8d037b3f48e9fd6d6e3ad47c67a7bb14e641d28cbd46a9cdc9ced85fd91485a17509b43892eeac5ee887f6fc7a1538049a0010508d146ce00eeabbcf8fefd95fee6c5259d}
\pessHexLine{7a8acfef3ebcbfba3cb9457051404fd81999886663577651baf598af279a633ad2b9384a1841b186c062e35a631d4d3bf704cafffcd8de7df8f8d30def8c1b9f50003bef3810a8492c0d4708c9a3f1aa51e26b5a8ef83bb481ba049a79b47f156ef2ac3d31ecbc6fd81b832d9cdb10384c8d6278243eb452a3f0f4e170db397f4b9c8141ffd06b2f230fde84886e76f735337c1decbf0a915ddd644a829b2df4}
\pessHexLine{be76ea4a684ea0cce247664480155414863182cc9c812d54a647ea8280a2fc8a060d358b87873c4cff28f3ba5164529dc2320218f9e8c88887b9d5ac7a7bab8f1ce6c26e28f5a595e404372a962256442a752bc0611e1ef2c44fe3eb71f06e310f64973b47c11883b32ab318d2babebae074a25844acacd214cd00878a07756eeebe8ab2d3116f6931687588894d2d8d9606ad69021385bb1864d6e82c589c21}
\pessHexLine{52933044bf951eb50dabd29e315b7f76b5c787c4aaf4971bb4850e098519f85611ac20090d4f1cd7337a1b5b98c3a498a89c81b028ee8c52383812831a793ef22d7ffef9fdd5df2e7ebab3644f20e150416e6b1e174175773d32d75dab0b716238662a3574791c0b276a83186d8f882dd89a0fef9243c0f6fc93a25d23741405ca7622c322b0a42dd7448bc5c3bd62e1a68fb96115e8908e9d6e646e03b6be6e}
\pessHexLine{78f893fee6ea5241e8d0e97c4f7df0bb1b3e9945dcbd397dc98a6a40c0ac8f561865bf3d5a125c1555539445706960e787824a0cf8a8a461dc7a64e4e30eeccc9a9373ca54af757fa2f0a2721fed1d4a919d48b0ad483677d4a2fe81b5adb145fc45f1721384bb4fc6f2e690b70aa61c5ef6595c4270b70a56ede0f3d1ed28ee4d4da2fe375e7c0aeb5ad714bc0bf620fd8c23eff4f5c131fff9fdfbab93dbda}
\pessHexLine{42a1aee2d956f8d9f88da69e0b873599f377e560fc6ff462cd546414ca226638f1aa40f57a7c78dd5ed741df5eb2d7c641227c11d5126ce257073829c28f1d0f45188efdc41b5b10b7f24633a47aa115bd96791fc7ff34e8a702d04f7a9d3f9d728c4af22a9573c3a981aa48766ada2b6699a1f78a2cf082d9edb9bcdee734e23476d33b289cd3efebf6f834eead6b1b5cc1abf08710d90862613e1665ee39b7}
\pessHexLine{10a2b09ad50c6249c2aa7eb6ac852dc09fad459d1cea731fa3f934daa773e91bdfd2d3a38239092528c8cb5433e81ec3cf9daef31cf23abe2a45d343bbd76e68de4a933689f9f0b2f9ac7ffa657f9ea431343b8a236561d49751ae3aaec3148745eadca67ed789dc58c3c560c23fdad585189035f7dd9fde1c96cf78f3616dd0feb30b11e929b28392f3ca9e3b72a3e7a7945f9311b5c1250349694a73147671}
\pessHexLine{391282080f67b2ebb394bb96d02a22be6809d5ca618d423b57c07de93fc50d1d06f075af25c638823e4456c80ff44762bb3c7ae94f18f63f7ffb8713e5de8d5db88054367aa8627103569c11c2a344d4ce5e8e434687f61c225f3637a294febcd59f8b4f18eeed8f17fb5410ca8ac8f835e36c454c3b0f6110a4c33a466f4ad5745b044ec956e4deaf1bad321172656dc755d2c3035ed39dbbaa63f256f044da}
\pessHexLine{ae6e0516c59d411da3b048549448b49c1f35f40e89b6a504a4b9584199d9daa16ee89f32eea768fb754cebb276c0b0939a620ae2bab235458b822862540a12a2a5557432e1edbb9a7374b846ca81a238d853c6bcdea727357fed306de10a4cec6085b24c844a592e07d148c9ca2841244ca1c12cbaf5ba7689d534c4e1c3931ef33c9b345a65694ed0a8fac94ea015973e71f51514c55d4f9480732b59a8c54d}
\pessHexLine{2b1f5d3c74b81d36094f1af356e10885937a95352f6c3c26cd66960b70aa3817c2deca6ca8751a5a8780a2d671d4238c5ff0e57ad2a037af55e676d812c7a0af463384f67b4e7e73fda964a2d0a028300695b1061b229c1cb1a95db914dcce1e5ebad716e1b753199b3f62ae19dc44100e2f6971a180bf99414fc9162c16b57231db6c428483ae97a05c5dc67a046b1e9739e787560ab45d7fd7361c10b54db4}
\pessHexLine{f3b087c3e94f8812ac97385931684f6f3c3215906a4dd60938b9f130dc4395a19d99a72805d3b997a8ebf75a3a1b65afb8133d68d88aa526aeabeca287710a88222633e2045a8247d5303f38e069ac33c80c17c5f37d8029ac84a606abe2d2413f90efa59fa7d5a9dc7c70d1b9e828a4394691ef1108fdc3d587e3b13051bb6d672810a770a60fe91b05325470e5a10f88c257d062c95a5478e06923eeceb907}
\pessHexLine{87e33522e96835c9f5a4a1ef285bf3666b655601ca54c4a96d57b274d4330b0cc13fa94fac5a50229a629b222ab5e214a8b42640d11e4ed8475c3f87ee22b6da0642b18ab549cb15693dbc0b0747e38af0dc51cdb030f85096ac810f0225535cc287f3e18f79bd1fcf87ac01d5154fe1bba66d4da1603460c9ad9c28b260c2d123e93a0e72a02d21a4aedf466f091f9e8787e4faf8bb9b370f0a37bb695f7a6e}
\pessHexLine{6b5d340da5c62c92c576713e45e513bd04c5a7a837ec28c96dd493c44c11647c38de7d2a9539ab79cc5afad7ceee1c66da94b6a7b1b6efa050807d23fdf451c96c288f07c573a4aad82d427af55e5e42a7f26793943b1b4131fd56cc2c5cd25522bb1581378676507f34dd6d7d38d3921004ea98add76e3b550438a00e7fffa8ffede2ddbcfaeb49a523750e859390389524d6cccaf87aaba1a23aaf2411aba2}
\pessHexLine{377249e3a80ee0a0b2e90ff27de37dabe65a96e4ba41e5b6d8345737ce342d1d6c49e6c28762a12388094cecdc260b5579c157fd3921ae45dfb0debe0f08438c7adf9887ecd6d15571b9bed61e574a8f9c1567d40e8babd1bf0e875efa8099089af17ba83c28c6cd22f01ad673d7c907b8afe7f487f6d7e3b8e0d68713e818d894227fa9ec21f0d3d3e0926ae6a975e47124f7947267748bf05bd717d41ec9a8}
\pessHexLine{c4fb7def68bff951d17b7c58ef6f8d38562adca922cc916c4fb8e95060a808273c97e8710d6d511e67b308ec6a966ae0a03429841dd7fd237ebdcab971b6958ca30f58207c6bdbc5c1296e4428586b47204eb89c6310dc8885e6a8c14e7ab3d1457422f5f04f1af0d6435a3dcba251ac941a68052d0db93b81bac011cf428f30774e65a6110da1b2c36a316d9b959f53ba77cc2fb79be723267d1f7c82448090}
\pessHexLine{4356f4481aa472b312dbc186b4392c32551ded4fad5b1455a99433da8df7dd036ac46bd8783e5c06036ec1c4a94d6db52a45375c507013ed779c4e56bc98aba3f0b94e4e9d76a51955698a96f3f8c870b7ef910207d955d931f724e03a45d8455d43a37b1732ddf6a0727b0bed3805806ee261b9417965a696e5de013f21b893db3f4245720886ee6ee89e48144fd78e95963302afb3f6e13991addc5a598344}
\pessHexLine{4ff394e5c7f6e84067f7b788fc989c0060c248a8e8bb552c57a8b3e9ad21b2171a92ef4d8fbab57c141f5cc2d61ebd5cb31e1bee0cb329de2a038aacd642d7b3729c062b47fd4f76deef5c110d8fca94a1279fb540acdfc255834392301e7dbabbee533b2d2282c09ba3072ec5058bdbe26b22536284d1f4b0e2950a2b29294b2a2562c81938db6bfd3e03e3af639eaf4dfd54a5788599b1a271a8e79529005a}
\pessHexLine{28e7a61953dc173d1b5c1634e6a6baa253d48a86b85eacb977bc5bbb9c63aa068bd05b5408e6a0718d9990c312a4998a3936a11a195194ea46c451182619ed3bced4ef7f99a4d8df5ffdf5a6f59a3657d78f73b9e8a328469a1d3bfee3fa96463fdd6363e390c2ac422c02e59a81f734c850df2502f0e068673ede56188c1bcc82901ed2637a7f5c08ec5496563a90dfec59f1004b68c3da8641c6c6cd749b72}
\pessHexLine{5f25da179df7777f5997573f9ffa2c847868cbb5eaa84a35088e57b79be0742094fa553c120b626d5379a8d5ac1c4bc581dd6bdcd701fa034bffae82909197a150492001cd9643c833d15197a2dff4465ab4034be2fd514d1df53eb545abf62646f5f70c774d76b9da7c77da9b81bb173e3101f35ef14b614f71b3dcc35662d376368a91b8c76367d1844615b6b1dd144012ea0ef7dda05e17679d1510e566b0}
\pessHexLine{c9b4e3a0921a92732fd628adb2b80028c384284ea1c59fbd0da3477294179ac2c7a23f34d41d055994280ad30991a170a2f7a6af8530e9344ad58791ae506d588e7a57b12245d3500cc7ac2b711cf9d0683fac0baac14f999ffeca8aa1c58d383d72941505be298a3ea2ab536c44af70adbce9b65ba812e41c34bcf0e27dedebd763ddcc335548516c7d7691473eddd61b63480192e4f061adb8bf6aa1a2845a}
\pessHexLine{69f1a1aca80a4671d0781fc0fcdaf5fc7dbb787f2ae6486814e2c07e9284623db566b6afe1957f1cfd2bdac048e66671a080c58a7682203c577d4800de33dec59fdfadf98f171fbebae8def08a2b247ddb90d243f1df13dc6943d008b35227d9bb929b30a85d24d9bc296646b573283b84601f1af5dfd69d14a1719ca39f6bf137088a4b048aa4fc5ab262745e9408ce398345a8b31acade94038ae219aecdf7}
\pessHexLine{2ece63c81bcf3615e705aacad1008c65d2b6a90e2e80b40be91d441fb9261474b757c8ac68e608b108bf1b57d7a3039d3f18286e71109239f32c421b620a0d75d1893878c540921e30ca25f4a0252bc9252ce0177bdcdf7376f7560ce4e6ad30cd156222639b6af1351578eda8fa2b7ae12eaa5450c5990548dca22b3352dd6596a7ac4c59dddf3fcca931c5a9a7811d8868f6e396bf206f4a2f2ce285790dc1}
\pessHexLine{0f21f2883c2d5e15029bdb22b820007d5c07dd437a4492b9d9fff0f7eb0688739f3f4c09132e094adc719bc321486c4bfc476441c0592f157bd144b3d376f492fa217cab951c6dbeefe4f5cb98ff74f1cbcfedc3895c52d45fc3fe1b46650607e79827478367bd8d59ab93ee3d948029c4166c2a4691ba2e2adbf58dfb23e39d2bfc447136b87ef589f0ee1566b641bf59c94ec46b6139d8d7562ec033b7a0e0}
\pessHexLine{cdddb8777aa30adfeb91e16e79b562b524f8d1b5bc05acc8a373204c369252cbdedaf528c6680675195464b9e31373151e6a870de623e37dbfd60d95490c110b4e11ca622e548c210b2770c6568ee29aa082a5d8f1f0bd9b5b810c6702b4a5bd12c37db29a5f873bd33032396a37218028d2a16f2204e28f113844a5c48bba963887f64cd48371a06b053f3797cda9ecc716e817e5fa13ec3c0cd652a3b0b358}
\pessHexLine{71a9842092ba9dd6ebe4d75c6c424bd918842c336eb1da9a478184bec13d14ebe8e53ee2ca8db62eb4abc470a2de96a0381a46918ee4e033b1ffb0d89cad707c4bffe88e5cb60a0c45fa5d85c2d65306bb5d37a735116649588755bc67f1eda24a439f13e368d27ca67b5669a84fa1652abd163ed69b93fbfba0f3d751cfcdbf853d86702496e349512678a1ab95ca2c14e6da55563f6cec1d307b9443c75d7b}
\pessHexLine{529f596be7de1df165b84f0765277d5d8d5e4d3afb513c105c355af9b5e4a3c47ba64a7b99d882d55ac5437520e16cd1084593fb3e4985f3e138d0f978d2f510b063ef884f882e26dc1b766ea829352a885a8d285aa2ea5b7cd2ff0f8b188ad1f6409f4eece569a3dea9e2a9548ef8bee5665750622b8c360ece139629589f936b0dd6a99aa3379c84eabb6a872edb1e7bb967d273620231baee566cdcf15a6a}
\pessHexLine{4f507111c3b4ab8b07658109a7052c8e42f4164ad5ee17595c09a5d67b82cd1fdfbde70cf04ed52da4a82dfe645d688c46713b88d21d1e2b86c215be380982a45a555b3148408016d38408fa2ce5b1117f7bf1eee2971f4fd58af180ef81d32b5185a0a44a54b162ad3e69d35ba50efde8aefc887da862b9f630361a5d83091ab7c7063cdf1dae6dad04258bedab5eedd4834e7f54c207ec408652a1c28ee738}
\pessHexLine{07b24b9372f373d95e856efc7d67f237fd26cf789fe06c07a00c1ac839cd747ad04d7b07720b1da2ae95a9390d5197191775a6dbc6a6d74abc2a4f19f2f651523e94ec26379b1bf796cc35abfec1fdaaa239cfafcd9848518205dcc02cfd2eb272515ced29639e470271e54adf73efdada88082a961fe71dd6247689e5e24c213e446c54b5a29bb03eb71146cbdccc273de7dbb7bf3e8901ca1120beb48a326e}
\pessHexLine{0edc87cdc9bd60a79dd426e047e1d6574f35631316af68174271e61d48e37339d6e59f0f1fc8ab776870bdb91608f8bdd2cde5ad5234ada02a9a91bc480a82b6c9b5ee8e95a5f086661bf57628a8c52c2c640add022b44967be13eef895338c65d5353f940ef97e6d47e393d5d1302d96d552d51aa4efb4c4db81c3d6c17fc70d8f3a4a477ac382c942e5e3487e089c85fd3a7597774803f75160fbc1988bfa5}
\pessHexLine{3030cd806a3dd27622ea6295c52be3eb43513447258e518a8b46d83da4963dd67bd1c617bf994fb5ad97fcdad5fbf7577f3d8d359d63298f0adc3646fcdd74105ccb616a633aadd15614e49658817686058268b984159d229d69e91bcce993a6c6c9f913762345804414590c95f228a1c8bd9a75091c86b155159fd3daed4bd108f30c6d252581207e90bfc1948e2ea69366f43094ac9af109ed3f2f98e08910}
\pessHexLine{996683065020a3b295abd3cce6a1a73f5a568e32bbde7153f2c409fdd3c5fb0f7f7f735e996c457a762c7170beafb7e1857bf5911a2e05859e5491062deb36332ee5ad978689025141c079c557cee6b6c16e8c0aa63e229d669075104a5e53295f5c372a6c1aaee183a8ab36baa637850130051445a0c27adc71eef4c4f9608df1fd651b378b9584cec5428ac393c3bbd01563b4a3057cb46630a7a7881af7f8}
\pessHexLine{58b6385e80435008b7b006d5de77df64366f8e5f3bb9e517a9b4c1d0c6e032667a381429de1ceda186da8c461fa59d14bd74834b376d861d5f48d75fbceff9e7db9fd749505428d68a38bafa0e934d7714b15787019ef23aa65147f7e1ee49cb0c49313c5493c5a53cdc61f8f0c489fce7c77ef181dafe33b746049aa2608436b128a8438160d88a91544acd18e54c21cbbe39c25998bb75b18188f5b61888b9}
\pessHexLine{a332e889d3f961d1c177b3e4a3200f443739653a13b8181ab6b8fab768ff30dad06e52f2272e698dc2cdeaa88d9b593d0b2abe7c2eb7e0b4d887de3f06c2a3598cb0dd3216026d04bf62a4b52db971a4f8a1f49512d2afe85f70535d5ffc91defeb59dc8e9164e1a773eb4d427d7461dbd3081f769507fdc488fa3f897ab49ebd0d3448164b8621d45822f9dc47fbb78bf6e6f6a6bb585ec9e98d565eecaaad0}
\pessHexLine{fca0e4712dbd9d5d2665c25108d1d0a55b9612bbf58715426053bd7836c2596f0e4940fdf1ff7e52891973d3921d49ff7287b4b5050e1b6c0cb49de98611e3a9939bc8427e32114b089102bf8c59a5bd76425ff2d4e9370bd79d28787d9ab19b00ac6b58e029d2397d4aa5530e9f8c69cdb88484e2d23ae6884128cdd697a7f2f3499dbe2861067ac583de0aad8d157772a5454e4f6cde03b3958d392b458e4a}
\pessHexLine{1c9e9410d60eb9299fdf55e3f8ac391dd239378b3df5fcc2f5dadaad235171185f70ff19c5693635c1d4ca081206a4b304646dced4d1c43257ed7ab1af9ad09784febf3ebebbd9ac3c9bed51a8214da49d2dc2ffe8cd258f8f9411b15572157941abb8cc2c86ef151fc7127e551018b67fdb69bdf94d7b37d6e5e5999870179f5da92dedff60f6e18f36c18e218bd15434a0739cce01f085e4b5f99af6a5ad62}
\pessHexLine{705c258c6f3cc75bb7b168f913a1d0bfe6707035a447239d621319310f82d546448ea16c90d19c5eef9b781e8dff06d3a313fd0febc6593a32024bdbd06ce74b8fbd1f6a374a33a97b4530fac0914516d9cd8d9ece455323361a5cafbeee95fdc7bb75ff82e3c47e2a764f6ec9f321fc696960a511502faf8b1d65a19326da4197201b66620f357cb1b8b87e9b99fdbefdfdeae309f22f252136e49c170ea260}
\pessHexLine{071944ba50f2b27873522be1857fa961e39e310b6f6e2e7912b65ddf6852df7dbcfc70718eba2997752db5c3b85d8cbe27612745d06a13d61d829182b74275dcf82a07243ac895a7b4eed06c4df1db4ced0ebb899cb4d9941615c8d7549cdd08e51992f3d1e7cff1ffe21d72f715863eb85eaa188b9d5477dd51f3f0a279bdfdd8af3fe549139155b058be0cd49405759b8bd86c772d295bf080d8f84e09ed19}
\pessHexLine{5af1022a3b09eb7a11dde9437eddd23f4d41a3166e52923369a3138ed9d8decac546db8fe63c878f288a17651afadf8b6032aab7f4a637ef5e35915b11a10f7c6837911d4d4adc7e6b16801205691413eb9d08fababc56d09fc00458b82b202c11fd56967ee66cce2b53bbe03437d7024a962a8021289712d234e2af559c9ff619d675c1a856c85ff37296338950d35dc652770fcf1bf84e13b87c735bab7ae6}
\pessHexLine{1ef490de740d0662d568b957c56d0aaebbc321b22bef3ae3a7d60dce4c63874177ab10f893a1e51d5378f3ebf9bfae2e4e70a5c1f8c9dbd4581b14d2b4cc183be365ae455251f14aa28ca533bebe896094a719d81cd5a5af9fca1d3bda9b65a32fcb6a75843db567c5614da5ff236ae32068861645daca599b9b6ea53d771cdfc44407e42b26f5fd7affd3c70f37b3beb816da532e77ef3c3ac3e8b1747d3597}
\pessHexLine{b3abe26323042c3c118d4acd537492952632ed720207e6d9d339bfcd44d2bcafa140db830045aab57255338ec303c5fe15e91df491e35d6d5f85be8210abb68d60af62de3326f0cb9b3bf5bf8dc2468f1e67297d79943e9d0999ceaa9ee94c4acaa27a6c47bd143aac651b05b748ab9930daaccf9dc127207d5c9ddd3da3e45b09d683921341954a8db5ab4105096939853cc1c5a98ddd90f5440d9eea375419}
\pessHexLine{b0326baf9cd1e7528f932b4b3aee270e43c3d918f70e250b68654ab00f91c6a3334fcb0507e3b6e6e1d0aa242e5c1453cff355133aa44e3e9c847cc1622390a7f4865685c0e05127a44d2258a13dc27546311987d86951afb238a8e2f639078e3aaffb60b75cab6bccd8b226e44fa8fc302e1850541818c7d4adcd3338e759d58f204c3871cc5102473962efe45e379b5b645a84ace72c90d5f425b6ef38ed34}
\pessHexLine{01cf693cecb4ed9ae96a760e410ccfa2c6a144ac52713189aebd6a3ac749d00febcf17bf7c38d9e2fbd0a25070e5e65bafcb29a4b56eddd27b59fa38870e5e30d4d72a478d7c08d525dcacc42bd35aaf9ad26def27311c2a30c2d113ac38a6f511922321f9ad845d3dfa8682c55b3c23e2c7815e3e359396c2863bae6f1f9aceadc5ebb7065b1a51af6252b7ee9a89881cc5d50527155bb022c7a0748f39eb9a}
\pessHexLine{a3052d76631b2775e9797bfb7805b7a6505ca060b0ee9283a7f220a5d602e3362e26bd8d0923b740dd9645a22f8b0b169462289baecf5b226f2f28543e168660cb879b92378a9f68caef49d52c96321dad34e5453deccaa9864832588ac90619aad90cc79bc972a3f5dcad73e330450811c7d04298752bba8ef43ce61d73718fb750a668182e08312c1f761498b2656aa9182746be9f3df29d61550c7a3a657a}
\pessHexLine{b44b835602d1bd6620bf1be8f80681b6547157ac744cf5423116caf5d84d86559f3f8be3e6ea4480b35acadc83587ca3a1c288f2fb801c6ee8bde39727cee6958622f2519b4393a1b84523bbe2897dfef8b7d6e24efa0ebdad3e053c1c0815f43a961150ef94e1282acd98f5519cd9652ea4b80d369e4d5318263c7f0ab702f8c27d43af996a112d741c7938ef0b4765ab505914fea90191e3ddb1f3ad714e0c}
\pessHexLine{a25ac5906ebf602ddc13261bbd8153084810702a2820e187b0d6165b5e78b3b58e90680d3d22a03cfd6112a777e27d98f1a9afe2dfd60d97257183262c659597a87bed3db5b54965faff48717328363633349340b5ac582858248836d4fad453957b6e0868014cd388a1b954fcb48b02249cb22cf20883bb2fc4920477f64838bd2b204414f8266a2ba1bf68f45b34c11aaf8c60abe17e2fd183b90b6e7d051b}
\pessHexLine{1d85bb82a26ea3dc52b9367a27505c149ac3d0bbc87735883f6916dc679ff07c841220f6abbb821bb9e17c14df6a5ababba2b53e87100c4e57c6d1cca5801cb812d0c75b76bc6c0eb77623f58442fac2bd56f8bbb0e2b1c56987d4c28c541d61e44ca3516cd6212c07fca23f119d92f8b269dc0631630a139442f023330f2dfd80a423b5d165462338a1375f23da37de213529ae29c249f14748bbbc6c1eb7a1}
\pessHexLine{c28ec38b1145aec5dde0fc78290ee4c380288a8464b3fbe0de5ca45e58a6516be69208bd52fcbacbe1e249f3b85186bcb6e88f10ad1e3ce169b8d0f0c0f854cba26a85d02e2ce4500ffbccad613ba75843d1738bd08d4708dafb63216a4f8c71f5f11d663e6ffef92f379a6e5a42e8635967302953a4de8229a3e83fabc858d38432744c5f871ed40d2e47e7657b57b9447af6f0ff7671620dd362a4de0d8df9}
\pessHexLine{5a86130512029b29f98c817a42cf30dbda22265c05f5bade51e85fcc4a11253f7bf4cf7cfdfbab93c341cc0404a8b1121216c83ed1f0bb466c63f28ec5e615b4b21307c0da64d06aecb0c3c5ec613f1aa6ee98c5db1f4f5dd011cca816f5e8a1f7ee2a927251f000c0aa58943dc6d36b38c5c6503541a5ec3502328510b36d9f36fc17d7b837074f3fe9e81e58c923dc17136abce82b34fd4b004ae875098e09}
\pessHexLine{d997ce2d8ac596af37afedebf52e84acdab347ff8ff76d9c96e78aa074db04c7951d843ff5bee9938af4eff58c8db8a8d53c8ad3b9434ed4ed3a5c2eb6c1ec22bc6cf8a34cbfdd70619a4349019f432d3740b9769c7882a048c188ba6b6c0c95719da0bcc6d6a1708dc4b0ef4a2c0aedcf9dc87f6d971f4f1c2fb89f0d6363272cda62b0e2e6f4d565b436cdecc5205c3c45994c55d6e22dd06f28f0b485f2ca}
\pessHexLine{1347bfe64eb7f382d2a09072b4021b9cb42a3747ef0552065d46fade1998ec6a770957d99684a017567c7a01d53f5a22f379f87f5a3f7ff8f13afefc86adf095d376d17b44e494695ad13aac08e7293244eed0157271342c9a02be89fa53569b4389a30229b7a2c2b386ffdbcf275df08956fa6dacf078a34c4a6879d9a4481410e2166a6d940595eb9e5bc1c83ef52f2f08c5e944744f1b18647856dfb65baf}
\pessHexLine{0af0d9eac93c2da33571419e8a111610e0a3489c6d9ef3acda16cbb85084d9a2a293efaee7670c7c73bb0bd906fda81ab8f9a72443816e53fe9eb2d116cf8a7c3529b62607815dfa04d6572c4711638f8f11a31b037f5e65ff7e6ad4a1a1d13f2d42dfdb6001ba71afa2e553f80b9bed549c53c2716d711eba23e6cd5c263b2540dfc333c6bf0d3ba85d52f244e0119b54051741aea4a8b3381dc50e0f535ed2}
\pessHexLine{4be84871bae923175923e10d3fe24b06e732f6eadd0d42a2b75d904313a4b03e79c18e6947c546598946ccd87341eb4644ea46d8043f962c8cd0c342443c97974de39ea3d198118545d28752d26ec479f251f3aec984ac8d79288670cc45e139d7d68e4465bade557bd14cfee9a2fd194583afb31033ab5a97db096fe554a99276c36bb1938e9db6a716a64146a9d284d8a7802320315df788b917cde2aec3f2}
\pessHexLine{e5968087724bc39d58e96d088a9b85f7b5321f9e0b4a088e4e94981b06d834374c8f8f2d7777cfd9957f7c77f1e1b48fcaac805216c457d1c60a942fc442872294a398c906fccd5650e6cde247d586d6501de0187b84e69f3ff42d9ed4a832e6346a34eef150d11e61d2a1afdf18e2a51377094c0838931ee2688e7e70eebdb8fa6a2f98c29d1fc128fea2968151a5c887360935ac0ea307a140114a2d1787ec}
\pessHexLine{e5c6f3b2bb816f82d68cf66e51547dc134cedb483dee7a19afcc4d6344c36219d12d852e3159d1784dd05352eb859c0eb5082d07319a9a3d1d2f4fcc47d757ae6fce6bce95cd2d87b83d465af8110eb74b1902257c36c7f211d1cf8e3f62191ab08cac95d839da227abf64f037fffc535ff346b533b57ae4875ec5c657ce517c8d826c6434a90f4902ad68d6efec21c960e1bc27c77b25a76dfceba6716b71c6}
\pessHexLine{2a9cd8dc3c3c085b1020ed8a062ba58c72b6132dcc68491a2e3ae9a814853c0c4faa7651f68f55473d3a9ddfdc21c1c48d48446477549b09904209026b22d2766611442b0ed962b125197e7db15890c26f0a223cc22ba7742b8c56239a18c3a0c5b18e9e93bece3a069ccd170a9ca33d24838ce2b76b1b8b9d32694115c78c3dbe723eb74fc2e3488ad474f8b84dfda5e704bc6be52ad44ded97a1b90a59c03c}
\pessHexLine{7d16f68c1bdd2ae1bdd0f4335f369f1fd62547a0a72b193d2c8b7eb77895168ea2b790565bb8567037a02d659a8865f688c3d2f0280622628d92f04af5b152867be6f1769d1b5a20121c0a3ada3360a1e3b19012900c13c16465589c57f358017319f14c53b1b668a10a21fa169fbb82fb49d940ce55193d733565a617a44e743437bc08723854b6f79cdc4dcf29784fef471102a702057fe4f8bc787607b56a}
\pessHexLine{e42be736bcd9e5a9fdb2b341fbb5738251b565307ce9235c772d371408848116b60cd63d31b17cd7defff9e2743f14ce349a1016166d5623c3e9a9db30165351cf31f8567ab3bed58893b76d5a7a885f46c5bba7e6b333781df40571102bf8cfa0cfa8eda111944a945eb9680968c46ced88ace08a2b9c0244179e10efcefd8951f31389bd397409dd386d264549fd481fadf11c29e13bdbf7d1d48371a3e2c1}
\pessHexLine{686306651897ca44156f95f67875f8d9d0b7b1b549664de4d816e6c4f00b17b4827d2e228b2259133f8ed6369dd4d67901bda6206e1aafa00b7f3e6df85b87ea49d1bd28571f3a15686f7a835eb41e5860468ba87b6db438963e8969bba41ec4af6ca948fa53c0fab4610fd1b6330a1729ba1119d6ae152cb7b19576a80b8a580931461b7a0c49d8610d6d6edad169685e5acec7a9b309cf19f9ab6dcdc9d9ba}
\pessHexLine{811f08b0d277d5136e08c96035ea42dc854a73cbd5f0a07193bb577b5869458a5394c9db7386fffe7437dba4b7aa176d152d3b662b381afa828665d7036f9f265d125a544893a18088bf791e547f08d13c3198fc61bdfbe53497e8e72a087625d52ae6c81546c5572d6b0927ee16a2d8b288b2a08716043e7675a278a38c483d7579cea067df194b33a5ce9863c50dc5d156e077b2ae733a611a5d967cf31235}
\pessHexLine{4ed762572811cb6d34a9287ca5670dfd9bf5fec3c5be38fdce9c8742cbf4b36bac41e050df37d2ec2c769ab4d03d17c771e69d3b815304d78abceba32328f1bc27ff6e7d1058383180cc0efd0b6f5b0aab777a9dc50e51e343d057b4a4d98134f472499b6df7ca97a94d49752152fad455f609879f57bb2514e205c0f17956b45e0dc3bb642bb2de18cc69df35525809bb61b7d3c5590ceab87d2002b65e32f8}
\pessHexLine{2de029362e7c54283351f68cbeeda8a115479733143cd6205a22ce4837b61891629b3608fa6d0afd63affa9a495c1f597d7d1f5b28466fbf708724ae28d48fb560d0025d87d5f186310fc4270ab6f14aedb1e11ce9771b75f4574de50ef39c820f69d7ba0fb634efddc696a061f45afdb5f90a6727143718535bb2dc3ecf5873472271bdecf35c37689edeed9a8e339eaf622a25d7c3ac92b6fd280a80b8bca1}
\pessHexLine{15066fcfbd6256bef7b4765398e0add9f1157378f3ddc59c2727d9c98d2656427d59467072715534c5e0951d329d7c8a85c8178c5ab86d6976a255077114871a4f0d510f4d4510e8c3fb137bfab213c28c18cae07c4dc9f5320279aee06c8a8db1e5de55914459cb1b6498e8754141ba8a5bd7d7cce8fbf76b9f4c05164f1584f73b18f1c76b81774fa71f35eb468c40d3d9da5ed995a260832f81f6189e7d33}
\pessHexLine{94fcfaa99cbf9cacbdb49433c671335bd05edef80388dca369db86a267120656128954e379839199f6b73eb118427fcd8cde7edca72f676fa35c6511a85150d1367175ecbefd1a2d8a31ecb2d94a45a1aff8435eb3061148a5c3b2a7109479fd54ce5f0e21cf882b248118d7661640ee4b0b5c60cda33895a260850b63872926c999c75202e2ea5474aabe6e5b1de6dc5fd186b25ccd682d1a14c104dfb4c16b}
\pessHexLine{f368caa37e5b8eba11c5a18613126a2b36a4e0aefb82520e2f9ac99d67a5fae95a2a22b2dd586a860ce7b1c223d61c568c22fda9e0dc659dc88e8fa8a288df8421f4a035335eb69b7e2f7c7962b2c1e12792af8b3a86823e1b6eefd93601b116f43e589f14f96a1f61e811a06f0acf8243dbdb17cde056394de42eb617c13ac8f41022c01bce84bdb469709fc5e0be4d44d0f2121df274f5556aef6c1da3bdec}
\pessHexLine{3ddce61b082e1fd655158956fcc0125bd9273120c590ecaab059c632b1b6e0a7e8bd9291b038a808db8cd74de3f6e90b178616333ce151dfa9ed03fdd788249aa7a911c55adf15eb2832d10ad64bd19a0ddcdff515fa2be7735e7a47d7bf42ba78cf16d1d6aa4922dfd78297d92819705c980e9aed85dd3776ac1d31a2da045a467eedebf9ae8df757278580052b5681632d5b1bd12ca0b3dc4d846da3d10c66}
\pessHexLine{1b45a885aaab8501783d2e58a790559b8ff69edd339bbbfa84fb4ec9c463af60e5198bd0003a62629073826710d28b9c30968cc8a29b0a72058507341c4c7bed44de9c09a914858975f453948d9490e84cd4ccf654eced7858a443f77a3b33b1f0b0aba24a3063e69585e15e3d9f3b5af0b96bd92eb7deea2c82b24ac023145e890026dacab92045a480d7ba484654344cd32bda09ffe9cfbe704afbe2ddd981}
\pessHexLine{028947100aded81561f2d8e2575ad66293ce88f0733de3d0b0a1a9bcbb43d591f31bad9b2288f3ca79dc0578a7364a16d414d5f5ca8f36603d2d3e98c271035282ab82c25c4b1cd93c872a4684cdd6a4e8ed655bfc5a12f2d46e58af193546ed116500844f121575cde2dd3eb146d33c6d99416f6ca52024dad7c65b2ae26f5d9e08bbe9e4fef59cef4f8da56616f411139a70dfdc1736b1ca064acb0ab08a34}
\pessHexLine{2dcca5cd04d43553bf2a3ee85213f013cacbdd3cd825f0bb77a702fc6b2dee1e165dc548fb507e81c203f206d5e3e16e76321691f7268e2f40895745e7bc8383888706fa5286f5cb9bef7efd47d19b799ceabff9978bf96efd5d20e4b797173f9f387490bc515788a12135a658ba8a112614e58908d83505fca295eafdaa35e765a983a769d4732ef58a991cde2fef2f7e39ed1b4191df20334bacd89db30081}
\pessHexLine{0edb738a718fd00e376fa46870f4695168c054bf77e76c488cfd9bcce6cd57e9a213662a1c5f0f79dae8cdc8787aae80a0e488c21f144d61de500ce760584c598539db8c7751cbd7d96f33b19bb21d9a403ab43b175676dd6f21018b0530ea4d381d0837742d2eadd9ac9d34b7b61206d381a8a79df26de6743b8acc861aa57230dacfc9cc9eca443d93b32ae1aa3c301243b8382b476efdf786bf9938abb5de}
\pessHexLine{99e55e39afcb9b51d617944b1c7ab943692e222cae08b377ded41f71dc5444c8a2d9f8d020943030e3d012548499ed350bfcac7b987abf994655a05ab320e4a4f82aaa6151dea66a1abc59156b2d4508035573d1370abaa3e76ee31533f9ee6a7ebc6cefff63ef5fd6a9b194b3dd082f5aaf5d8fe980478f0e5497b847e30b15312005e2d8db5482a6175c68b3e185e95ff36abebff8cbd5871b81c81a432d2a}
\pessHexLine{15f4d5591a1bcd1c62a84a447d8ca2b906e446e836398ae3cc503c14fc6b02e1ee2ea5eda74fe62ef9c73d2957697a0f5be44cd17f54430197f292c62d9e9b629f07b72b8468c4d9a242834bb4319b574ce6a6b4d3b69a84889749029066e9eb64ca781198252422e13be83aa9ab7158dab46623ce8e8acfa84e85d74ee43c5dc442436e4f8781f5884a50db9786c919ae2aa334459e94693150daea6d6ff193}
\pessHexLine{ada58c82405e75be7a3e672130f8d02a5d59d9d2904a816fe4388abb118773705cbd14bd89a48053e857158e58366b45b73e5ffd9dde9ceda8aec077d493e97b2c63f0781859d1768077915d59dc9fecb6710456e869c2bfa935173ab24af34569e25f7f78fb4536ed77efc699399e28ebf22970b621ca4cff45407e33376f0bc6663e12f95cd45c77138611bed3e75228ceb37196f6e219bdbf987f5eb70414}
\pessHexLine{a2968f17bea8565003afd3816d1304ba0b6b02282d5661c23b2227ab46a1f1862060551cea0f17863d6136b7a4b805ea9db7a9b8ae2f85a380a8be119a6b41fcf1a84b0f821da27142182b4f47f1be6854df0a062dc5574ee776dc39aeba84711577fbb574c31c3119e5c615a7202e5d3e5903eb2beacde18c318bb2ab134a57541ee1a513fa4d7b7f72e6ac21e2c0999d054c738da0688fb379b1494d23985a}
\pessHexLine{01e05a2e750d1f6ac335d351d223d8fec89dc8a3b3f8f4724e0424fa166f1edad20ab0872b7af7144ce65d6844dcf83fe0653f15834410845e83be9ba29316d80b51ced7c9dcd19e8a75f0c49c2709a7ba1c9ae353901930bb569c8e466fc558414527d28036142d7a985f218cfcbaf9dc5e325a90831e2f3be997586b6b0e74b8999a950b96b77d586c4e91bbd32755062987ed83a0862b6218af9bcfdb0feb}
\pessHexLine{e7137fa8c04512c7626df4a3afc76b1ca5a6c619a132e4e4fc9b76e248884e5b6f8ace1bed787dc8574e0503e8b37033aad56402cabbfa3ade09ebcd8cca4e43c43d04c53eaf3c266c98ab686f4b990b3f3b561730b239bf7842b761680f870dea2a4d5f6722bf9b9d009ed64ff4da6355a401c03c33927fa6087bd11fe3f7d1ab576a7af9546e696bde9124101949088679bdacca3d818f159a5dad265029e5}
\pessHexLine{d6bbac26089f2d6a450342d50539582112f3ffc7e4ee529e73d389c854adb380289720cf108e9f09f3b194a82bced4498ea260de85b1535650ea06273d7dcdf10da679c7971d63273b0be2d101fb19c5462db2ce41a3530c4ad6019c4d539a697b880e0e2429ae0da7a64ff3a5b33a946dce6580b480b5a52265f57d63f863624d0adb0a3e463b2f196b443dbac214fe2b215651d9e205707b1394db2f4eb05f}
\pessHexLine{3edbed8099bd625f1464f7163ff96e5bade45787bb403019f9a644294b459d8e6e318ffd2b55464769c74ba7f47f5e5dbcbb3d9b8834f64e4bdc3471c1d4135d81094d7e3a8122827c69b123c172b54ce347c3110dd9a2b95e9cdb3e4b117d4df54bc353ba51b57ed2a442316a7163a8ad403e3487d1c5bc36623f6e200fea31c19e0aa675a7615f3b91e314ec6b789a36f4c3cbcf668fb8be42f41a87cf4be8}
\pessHexLine{c8357b8500818db093c70373c743d87baf8dcf6828af9ecd19ae37c5a76267a4710cb3f734b58b2bcba5605e52eaec83431fc4819440c4a5b74d61a4e4f1269aaf9ece1dc167c19493726d3eaa495107a7654b7011db4adc310c62e3567bae3aad5fb21bdde6bb07a4f35e3aa51fd6f8f8fe3d07a48783d909135b493f3cacd5b452156b7689487efae830cd31de3b84ef85535ad64e7359bbae5217e8689a7f}
\pessHexLine{5826e3d1f9fc72b421df3e2613b21055ce22581bfb85997a282c566ec197880759761b7ca0b4e1955f124a2cb3545421975ff1f593bab98e90f34ae8e27b93bd7871434dc415f47e818f4ea454741093572ba2d8661081e504947865aa0faf9fcfed084469a2d2675d05df087d895843368402f120979052adce266daf2a5c8b619aa32a3f2804cc2814f7fa39dd006df630d6cede1015d15819f4272daef042}
\pessHexLine{29a2003d061f6d77415fcbd2a62952d484f9575a36d517effcb73f5f9e1c882fbf852db8168aa21dfa3acde4d5c5d14d1e91faceac37b24d12842c8e2285a16f2866a87966658c17afe69b4af55f4b9937e74e8976c4c0d158753cec56da2e8a37650d3a589a02d4701c2d524d91448fe8724bf5115187fba6f3873ffcdb190fd36e15f10b91e2718fc8895dbb2b1b08fe083377d38faa508e3f68306ab19b6d}
\pessHexLine{624b2694a4dcf5b29572cc42586c8d0fef4eaf4614e09a164017a29ea5141a7705a291bdd0feb5545f776c98852b0aa7f596ba3db654ed0d8ba2f6d2b9dcdccff8d11b40ea9c768852d8d666355de9b1c4dd0f3bb09e397332a19ac6c9262c100f632e20c378e92cce78451e4813d2c5b2fd166ce81ca7a72806e1a90f4c473739f7d3347723752e14a82dcfc18fd57cf78ba77135dae5afcf3adc1a1d9d47f9}
\pessHexLine{5b6ecb8319e2121a3ec4d644685c4ea15315667ca2e8c84c5b959fc4d01686b0e5a573f98fbfacf7fbf2c491d839458c95f3c2d21153a7c9856f5b59b970fb29a4d9a3efd795b24e8103f32a518d166c08a58f574f845bdf79fa951ae7ecca750a5d8aad0d795a6d54010b43e3a752a319019f16a360e6285f5f95c6df40bf66b8cb60f789133a9f47e9cbb816a8671541464997025711528b12cfc85a28b49a}
\pessHexLine{2deb7831a2535e2c5a2980fb4cf11afff2799c639880f80bbe7da8758cb97186e1442ed3060e7ad1323556544f8b5650782d47fe4114400921b717afdbb71ffb074c906fac5b2d450c036b141810dd0cd3e12ca620a7d730fbc2621670b526b21529a7e5268a5f5b2b2666635e3a973fbe1b67be4462d746d370ca6d941b63f6519c0f3820358c5d844b448aebd193b8e614fcf4c6f8ad7d8da2487b7168fbef}
\pessHexLine{9443ffd82ebebe13b1019a2403ae1bb430e1288165c12151a29493d75470c5f1b7280e135cb55ae95b17e16dfb65e7159f67f2f643fbf3c952c91d2121117eebb1bba9093a2d88a640ba308ad65e39ea1785b909725578456fa51da51e42e3cf99caa1672b3430ae0b367e3dc6c79f3e5e5296fff956ef7383f131c713a9526752739c0e0b0c8fe380761cb1252914e917f45aa2cf51dc5f5fb0382b48c75998}
\pessHexLine{d63e69b57edb29bebf210aa98ca4a4ec84931c6aa6c38d8a284e8fd30b60366dae116b6bf85261b793852694d5b42106f6df3e7dd3b95d9f117cfff1971fe7d55fbfaeb6063bc96b41587cb17e4f71bd5d262a7fad8d2120ac054fc3bcc277afdbed5522d58a35e9833f0bf93d3ac7cf6d2f270bd08a380c8eb9b7d5a83dba24de35270d870361331bb6cfa6a628402f166f142b33b87ed8468bdbb79cdd71d7}
\pessHexLine{7373f1991a9a11c7d124d07fa5806315d1405be086b3b12ee9ddb516ac8a060992df221a6179bff237dd1f6f8f307f8651425510cbb4d2724147ee4943331429443a4fbc6c410c8d5982ff62d5f4a2d739288dc2ebd1f86f3ac11baf2e5577708761a6c1d214156368506c55911e53de91b59f9317afaf9ae2f24a8231623666f5fddb379fd91d240d713e6aa142179e9c58fbe54856f44bbbc3b792631fd567}
\pessHexLine{2d4b1bb2b2d18e8a2cfa735bb046c8f0dbbfbd1324eef3d2f7129440df16c97b7d323114d2b8685c2e4299fa9fa8f3e7510ee94c4a864433b5b34d7ceab6fdcfdffee1cd2deb6db3eaaa76d282950e7fb06cd21c88898b30278559cc88bb2b019f142c75dcdc6335cd417f4364ea0563df0163b215a377de46233e9485a57a1b53e907bee4046dab500ed50243f8720c4eb2f5858e7ee55ef5c6ec3366f15dfb}
\pessHexLine{f0e3faa9ddd0d4d2c20cb60a55fb4aab90c1b030a6a0352aa0a4958ce4af62ab42bcf22642f179b58d1419d83824f3b2e111eefe6109eb9e9cda0541497df14eabadf3dc212b89e06fda046484694c12c6d7dba20094c37bc52bbfe361743db9097fe14c0e51cedf0acf5d9dc46ba5118c3c16d2e1c2b7e1a8588838056942661905c63c3cfa7b03a363bf85b432762853ab363f999a3197738f7601c926f418}
\pessHexLine{8da330cbcf99861503a60b710abf8a2ac7a645494b9590efa416683a65ba5169107dfec89f25a0cf7a0abce745a71873ab873a3ba287d84facd5f1b2d61ee94204988661ef3c11378f7504fd06924ce6f9f3f8ddbb9beb41436904572b72e85139d285e37e9fc63d8f4569479536e326e7d3d054a24d1c1fe295dcd2936b9d6ecfe09e37925cc7f935093144c3d55a4933382a1d1aaeb8da27f89fd38e2cae4e}
\pessHexLine{5132f2a94a0aa6589baced2f9fcfd9445c6da25a6466ac340a02badb6a0c845ab748dfce0ec950cd871684aa742e9ada3255e5b8c9b5974fe48e3b7e6ca4517ae6e06f4fd4e4d11bcb9bcf30b45fcb5112d662ae653427e0bfbcc58a7c06dc41ecf3e772f63230d03688fe793b0cf578a84c0b3c572cac979e7a94e8851190e4345aa5c9074725da0cf401ba17acd3db2f018d3f61244568b48ab5528d3b2c67}
\pessHexLine{377e5f05450e941ce9490a281316174acc59694e5f4a48b53e630eb7553b7d326409317267a638ae15299f7a074af918195077173a277ba1148fa913dea9098955ed2bbfd73306bf866627066716b1416d82a95cd0e965c1cb3769d8a291b5183d1dcfe2c5c2bb4320a3f6d2d06d8d74a3baf6ec913ff51c9d374f8caa786cf6ea531140a4246cc131f13def8398489bc6d1653811a9d5b0423922ffa2a274dd}
\pessHexLine{6b633cf9cef2641e770708c13cae0c6ac5165a38be1d0a7173288f45eec8f5818804b362a4a500ae14ab2c2a9e328d96ef9361d6c93c7ebf1a621ee72f4451497b2cf96ee616ae57f04915cb09cd2706a511537aeb9c6e6952860e50dae49446f46f4dfe5991f3d344ce43259a1d06ed58138cb1e8390b777681f3853bb9f0cb1a58854dba6ab6608fd6cdc06acd464179ff8295f1ef5748f99ef7c54580a410}
\pessHexLine{829eb50a432889ef69f6f0dcc6d219a197a2ad8ba4f571db663717dc6623eb1514d89e3f8d034c9ccd6287d6c5ec68e357721c818a7b71e4a0b58a1461a038a9ec859be64c78bd69c1f47638db289e95f08259dc96f6cdc66baf06020461b916e5072dd508980c1b01afce1150b1c2dd6e6b71c0eff3d8895aa8f98237f1f5a6efa4ada8186cb295d6b9b6f2435b0012be954ad15517aff4092537e45a43b51c}
\pessHexLine{5be681c2a9d68b0bf92593b855ce1ddd2c62d73e35cc90c322954e0dd0f7d26ea04ba64427364cea121551281f6950f3a48954e75e32879bb0c66fbd6b142d7ae328320de705b78d857209d226bc3704716213da55dc5e21c491c9e3ca6d7b8ef2e219dc2a5f54d2564af4a83e904423e76114c069f81495cc1376c1264e4d6c7ba1402d04c11c6c6c70c45e2f9fc8790a6f2b6e85448396d8e145095ae986a3}
\pessHexLine{c3921b55f55d695c7bc45a0ac4c036a1d0ad48d4772f88df7f681797e74193c237ba115734dec4dd0afd6d35899db92a0c13c44091db5f4b68e728d64b94d5672fb6d8b27fb8d8e48f1f2e2edffce3d5d5e5973a975b16611c16a40534c213a3e6a8a00ddfa95aab5b33e81b9360ef6dd380dac663d33c225c13caf1ba1e1dfeab96e95d5784054b75bb32c2a95c6bc78c3e5630a2801bef4054ed6644ab2244}
\pessHexLine{841b923d2c236c339cfbafc7473f4a8dfe76e21cab01f523b4d045e315f88730751c871d555b38fc1aa72745537270648ceab81739af34143fe2bb730cf8db8b77df9fdce728af393d48a056b75bdf9d6fab89c6b7b54457e8c6b1148d081f7354c8f103aa078e0b50c19a871b934fc6fb84506eaa89e7b267d6feaef4ac88aeb43aba024b0a1a4673ca5559885ed3ada71572cb0a8648c659a494c530db0bc6}
\pessHexLine{7ef3eb9f7f5e27f515156260b5b7bb3069d2062f39e0ee8ccd40c77ea3dba8b9884371595cf5556d55fede2b97bc45ac5e3285efdbc589f08f62ad1348f46670a749f385f1c29fb5c20e9aa7e168a5daeae450434b7d87cd8db0c2d0d23fddd32770eb5c014de8dee2445e6d55941137cad81ac5e8e1f5398ae299106937be6432aed20e6202338531fc78f2eb3fdc54ef5048ecca7b19edc782467867692bb7}
\pessHexLine{e3caac383266c2e7422f3ae51ab777c90cf145473d7474a93ca224768c2f5ef2b91bffae662fc4d8b7b18c9010af1d626139d42254b494ddabd28cf858e5fc19081f476f2504ed88dc69607fd2f0bfbdf8db9a37a50082a3027322d0059ef14ea0b452dceb349503f7f52158deb818c30b6cc7623385a4bbd8984a7fe6b89fbb824e8e1c4f1af170c8488e2b7eacb2b20b82c6002dae99a7c28e207858938a04}
\pessHexLine{b3e9f3c8966afd3d6777f1e1bb9587a67298d2dd319f8283f034ddc78d6ca69e38e8bd70db23ee26d42eb61e041a87b661f26cc782a4b415bbd627737d3f773e477fd29b1bad2fd8ce855d695cdebdd23e3d0386434588ac16a1f1d85768db2c6ec38497a8855706a00233a32cfab229dc90d20f50d449dfffcc54fc13f5425458c20779a2d35d52446150ef6a60d589a35688ca7e5d00b53efe5584fe2ee6c7}
\pessHexLine{75b8f39d9efb0e6ef6b25548ee821698c863986e8ad1c77782e9154307da713bb4517f5211c96f548841e966fe83c6fddf0cfe0f5cbe5e5c1bb7fee9e7f7577f59efb072d518ffeff5d47eba9afcaf7fb8f85c50da2e7f75f2777eb5df5ffdf4abf6ab6b90fa7ffcd43e8c1fd7fcd568fa8f5fedabcb4b6a887fd5fffeabfdf1527ff1f2ea978fefd7afdeaf9f2fdbdf3f3ffd7ebf7ef9f1f2ef7fbafeb16b6a}
\pessHexLine{38f7e9b7deaf8fbfaca989adbf5c5c7dfce54f1fdeb777bf1c60e84fd723fee918517f23a7f4e5eff48f17971ffef4134b78fde95dfb69fda23ff03f8fdfd5efff5a931ae8467ef54bf834137ef35dbbfc3b994f00470ffc617df9d36f3ff69f2e043faedefdc3f187ff2f5ee17ff9dfffe5ff03504b030414000000080000002100c7203c13460100002805000018000000416c6c6f6361746f72436f6d706f}
\pessHexLine{6e656e74732e6c65616e95934d6ec2400c85f739c574d555e819202d52a5225042d5b53b63122b891dd913a4dcbe03a2eb0c6b7ffed17b7e344ea2d16d1986c5c83695b0578cb81d06f110459bf9772433122e688dddcda1c5b8cebd231bae6307049b15c33a59c9cc1175af30a2ade3dfacc07dc69da7dd4c43d67e55f431895423844c01f6c4645dbe0c357ab9a22eeb1d47a59652759dac3102718ec41f1c}
\pessHexLine{2621ce70f78b2e1869cc30b8ea40db0cee04be276e2bb198e1ee59138ee147b4b7093ce6a800beabb7877c659bdcc15e3460f84cdfd9a266782d611e408f737c82be7f53d3c1f4c4458fd6fc865d8a58b0a717d410d1321dc07056c2264292b82d8ab7f2c5fd830e14199c4ca8708b9939e0e02cc5bdecc8d280c55d6ee1778a867a7d301751173b2cd241c9345dca11c71b6a32a420d9ab0b37e5eea3c647c8}
\pessHexLine{5ca07b8e13ed7a54c6c136ae7c2bfe00504b030414000000080000002100b641b8a6d50b00008e2400001a000000416e616c797369732f4361727279446566696369742e6c65616ec51adb8ee446f5bdbfa2f280d6ee7177321b84d05c8276928c268a02988dc403eab5dc7675dbddbeb55d9ed9d99d4811a0d5c21320f19c9748c03b12ef7c001f315fc239a7aa5c65bb7b76168488b2dbedf239a7cefdd69b}
\pessHexLine{e655590bf6ac08b3db266de65f1482af79fd5cd46d24da9a4f5209f05528922c5dcebf0e239146f35fa4c57a32f970f601fb8cafd22815ac5c31917096a7459ab7f92c0aebfa96e565dc6661cdb6fc96a5057b5655bc88d397ecd99c7d0dc0abb46ec4649995d196a50d0bd99a176d5a7080252e58d32e1b2e664d9bc35123c222e28019a6198bcab28ed322141cf080cda2cd97bce6315bd565ce5ef1baf458}
\pessHexLine{58c4ac2cb25b628cee625bc60b51a78004fcde20266b1b1ecfd9ecc34911e6bca9c288b39f7ffefcf9fc5394404937298171d644f011b38b74fdb38ad7a128eb46be18296d12f315abc25aa461f64b9eae13c19c1b76c2ee7ffb6776ffe64ff8e93247c813973ebe6727e7ecfeed1fd906fe7ecb2e415e2ee67558ac39131ea26f4e00ca25d20254f0795d9735737c89edeebb6033baa023c366cc9f3e7db1e9}
\pessHexLine{c87d964afd3e4c713ba438618798de7aeccef0e983b63777749b748d47e903808466b7af4e7841c4b270fd30c763a2fed479fa42cc8ef7139d80b39435cf9172807ef420f913620085fb889dc31f20bfbc650d040dfb15bcf1fa172c7ac41bc1abc7f20e6a66dd558e3802e6cfd9d3a93e11ec083e674ab5f84c8c0016b1424120f92188015bf058de044d1b459e3621445c4066a4e30510aa31e235fb68d7f7}
\pessHexLine{e7bfef0d022430fccf06d2ede1bf43f75092be049d000ff3dfd37f0bd9a866af7df6afbf4b19be61af0732c089f2f86f480287648683b7df82cb9fa18fdb6a8728f8ddf7404e0b8c6082ce00d0c88a07ca05a778b71215921e789ba06f312492b42c00f82615091cdd514e63e79f18e722ef5cd03b141260d30400e866492b11f49084d79c25780f0038e09f65ced7a16bbd7b822f49363104a86fe465f8d638}
\pessHexLine{ca423a2424e01af9ebe9355c9640f37fa3572721a21f018c7c847aa29eb57eb77bb53f03bc33cb0603a54b552d6f83a88483f003863a27dd808f405d04b5b4da999d04bf8aa356d2b69300f86eebd2f1cc32ac6dd0561b7468d2100a11b828d3efc8a4ad6552698a262981fd23a79529802e3c3a66da665e9759160a898408f71b5fbd5d76d697fc8fa0e8412b6419c608dfe9653b130314e4f3a7a19887710c}
\pessHexLine{ceb20cca5590819389050b05a24f34c57e3eb9065f0a4949ff7fdfe955447a03501f43c1dcda112bf551b645dc58c9ce49f0ab30de71d7b9dd1d1d42e84f7bee218330c51393985438da319c951a44c61881a054244a1f36419d38c7b27aaa5b11bb2c3858238040befff5b764b7984769cc5d66e1e60899b71942e20758b0288b82af839a0a6542d7ce334e386155417e0e970d80cff3aaa64308a486fa2148}
\pessHexLine{f767a79f985ca1eee06194581d8a93e0d77d6d8436091bb71324d7c758ce3753caba038dca7a2cedb3610efa240884ee087eab6ec9b9aa14c0394b36ae9d168f2d7c6783117708ab4b955d82445f4f8ebbf3ae622e062919d50641c21ced241bd77ca74bdd7eae55c857886c55bb0c4b5d4e6ad5206b0459f332c7376847a83ad21fb6005294751e40db8c8caee1390ab3e890efa39e0fb7797d0b5c11910092}
\pessHexLine{139cc38bad2c73ca3aa48cfb377fd044d0bb803b8f59678a5b6fbd50a4cee08fc43615079bbf9a3769dcf2e7103038a3bcce545e600e243ca4c632ab1bd975dd08e4cd46e184ee3ccd4390c3f9e73fd80fd8ceb509ebd9e63d083f7d9141f271069c8540780e19293629afaa81f84b0a3035243dfa168858c957488619300b77c9be1cdd1dd32f79067eac84d630b21290dc989903c395ec99fe03a69c64a772}
\pessHexLine{e94e07ac723652c84e363d6356a53ff6122a84051beb8fddfffe4ddff376bd028b65fc9a25d7f4582ec1890b76ffdd5f5b2ff0ea5576ffdddfac78c1e825e9297a250a7f09932ddb13deb54c1ca0104c1b014b766ec7696d11259d82e6f093aa387abafd8e08cabc505b517cd85954dacea439d95ee3cda15b299ace9f03c505a3426c35cf7dcd7b285114368252cf957984f4651eca157c5d8cab35657ac850}
\pessHexLine{affdc335da9ebb86f56f9460ec76ecd19daf679339d006cb4a83d4cdc442174e7afdd470b0b2c792e1d0a21b9d77e671ec8a06c883967bac08cdc01e0d1d0dcb1f2853f905db3fb581af069d9cc993c5e93e3bca36e9214b42b725ba1ca05a9b335396efba9973e61f30efb61fdfe8f3169212d7d6f1d1b051676db12ab358a11970003b9593ddd014d87b42188c2c60db67d2ebbcb4573bfec9b98fe3ecc9f9}
\pessHexLine{8d4b9e22819ac3063b28f564601c59a4b103919b2dd358759d85b45f5e1638bec9c69a925b730ac357938af43a15b7bacb96d3c07fe945b8319b3ce845326935ead22be349582bf3b4f8f4d046676bcac35695876d6f77e43883664f5763e520ae3b07fa4f0c1c688be795b8551ca6ab15a5e8643b2ff8138d1db8c6c9357b4153f1e83d789425ecfeed6ff45061068a7323339a3901f0fbb77fb10790c17b72}
\pessHexLine{1083afa3c16a91e109fa0f53b6365e02ff3f50b5ba4614b413c01b30d3fbe9c868d8b5ea1f5dbdbfc72576249fb2da6ee0704fe94486b0a9408ef6705e1fbca3c64b64ad7671b73ca31d31906ec34cef95f5fe2a158d0e072eb7cc6d43fb5e5cf566e50dcc4fd4b733ac24895e0fe3d2376eab2c8d42c15507a65b8d46ada4cbb66671da545978cb631636100d1516245a3313791acf267899bca8495f711625}
\pessHexLine{651af106f021ae3c8293811d128bea2e4eebab8ed112a6296868b34995429b5e24658690659e36dc03ad0252d30013b85104a685c0fd00e2a545d50ab44209cd82228d34430a795a665bee8f7a93793e884d43bb7db0af4bf0f02b4842027c89a945c09ee0b1424682244d1e66d833fe78eac43af7849077fa3b66e86a5c396fab1e47a343cf09ce79426dcf193bfed1e3a8686c4edc20c9a60a0b99e534f372}
\pessHexLine{2016a5006f0aa9ed3c1a6e7fb747c77069d7b7e2b8dfed5eb9900da7338cfdb928a14d22206a7f2917ece01b8a80df0d3dc9f0992ada3f04153999e464ebe2ac64df3b7d67b38c2cf966ad0db4d5e1857db85587118df47dded52bdae7f8b3686289197562e1d1a5a138e60a335942e97bbffcfed487a7a1b4fef4c29d5e76d5d5577ee4ab821fcb66cf5fd865af8346099f929d2fac21c0a4cfd4eaf9b19de5}
\pessHexLine{2fc1679a80efa8a451d5e572b92f9322a1ab2b2fe0cade247f2a2f1d6e53d207b729a7fda559123feb5cd372e8fe08af3b81555b50fa8496179b12751ca01f1b11bb22b18940502fc9b892b75ff03a434b36a267e4c3ddae467e55bfc8f41a1f5c85cc8f8d6d1f8c67dfc4b22f7b05cc0206d97f672c2b0a884b2940f51a209d6c3ea2674606e52a51df55a2c540e738c3a0d554d89c4b842f0a215ddbeabd92}
\pessHexLine{48aeb2e4b88079c24a1ff67ad0723625d963120ab83ac9501d463c9ef904e85ccc8eddd988ccde0d90dc5fc2b422e486552db6121441c3e08276b498544d58ff0723f2ccd1060d0fc0b568b778da5973d647f36783bc3230445b592b72d90c919cd378b8f184b72007c4ae891b656c9bb5c19ade5e88e13a098c0a29c3da59ca6f7006633236cc320c81836e987315a17ecc761b0de56883b7bee55ca3c4154b}
\pessHexLine{b78d8d2ab04c432d85b84d769e9de10870e79fca3e0a372f01b92e9c793f0964d3a594b1c2e50f717f393415893f5adfe0e224d9d97ee7cf34cf920c5c7e65a7bf78314a5dab8b83eb605a2a215f3dcd32fbd700e5ab9783a822c0a9128315dab9d5ba82575e5b797835fcb5e8a854a800a75b7fd972f4b47fb9186973bc6f93a5ab1beece5953d682c741a37fc60788c4a8a16b37751e57d54cddbca74ac195}
\pessHexLine{682f93f3a8704c15ded4b93c0205b87a4c4c1abdcb016a26fa0eabdd91332e8ebaa419d0b1fec1a6ff9fb48df39155bda6599f675daf8cc1c4be7157fe0a72210377f0a30d7a6c4c4949d35861c8696dedb1d058651797effae1e182a8765cca26ff648f56e54f03d073291d8f83e5b066818dcedc843474cf2be392db5783ce40158951349b22fce5bb84049abd788230a17fd6a2b21b35092675a1428cdd32}
\pessHexLine{59f5f6b55c034d0c859285d743b7f5a462bd44a818fcb2137885034b2780d00260c695c98018487c39df5ef35a2814f9f3e6b1dad760ed1aff339b7f03504b0304140000000800000021000976d6460b080000e91b00001f000000416e616c797369732f436f6e6372657465416c6c6f6361746f722e6c65616ec5594b8f1b3712bef7afa8bd7523ed4e3647015a601038480063b1b083e4600c3a9444491c77}
\pessHexLine{b36592ad19d91b2087c5c27b0d907372c821c91fc87d7fcafc92ad2a3ebaf518191ecf3a8001b7c8623dbe7a92a3da4d671c7ca1aceb8c9a8ba6fa523bb992e69bce2c2e8cd422cb3e7ef417b88059d7eb855c00ae2b2dcceed1357e81689a6e2ef06c055fad25346a2b612e9bc6c2b2332d08d818b95437d02da1d33213c6885d85dc9646b412ae8d72d28272361cea3448edcc0e845e8091a414ee3be48c7c}
\pessHexLine{b6aaeb6d62a83379a35c054fa55858e22f02536190bab356cd1a8964cd0eaed70a3f498a582c90214ab4ac6a058f3ece341eb21b3197f08fc7cf9e559f757a6ea49317d1b2acdb480dc7b06824ecda4def0409b272ee142a955967fab9eb5189674e3809b98609dcfeebc702d5904666400a6a818bcc0734ae306c4c853f3652bc483f68a76e641d1699f0f63fbf3051a0a5edb9400394db21095312495a2309}
\pessHexLine{0169cf365bc8255827d0f1837693a02f2e4cf1c0ed4fbfe6c1b9b856547f2de113fe87d2ccb229e1efc255afa4e9503cd425ec117f7afbd36f59b6316a4b0b246da99a065e6b08967d87f4c11513f85cd1faedbf7f878bb0a60bc817c289d1e60f40d0d3ce04b5037882110b39ef16bc1dd01c7f23e13fe1f96519109ffecd7ff0b282c984236cb4cb4a46bd583e11407ee8fb8ad10ce792212a2aad8a62301e}
\pessHexLine{631763b865de983d0f020103902bbd5073f6e9180b3c76105fb8a2229788de914506b308f26300a210e659ec193b654e006a8960debe799368d1641d4e836cacbc43da317c9329cc76c81519f59c4d89e54a6a6944a35e29bd0a07af955bb327b56ac87956b51b784e165cf2f2bcd316aebc07d51a29585d73ed694a5cbbe495d90eb3c75215d2562d280dbd35749009fefb47e0ed092ee3623a285fe2a12b98}
\pessHexLine{820a88d0897e8672afc202ec71284f035273545d8e78ec9d912f31e76465776dcbdf67791c855fafe76ba1577f6a048e1977bd0b68dfbef91eaeca14755758bb7ee66078af4055e88e7361a7de2fd8b0029e0e32ef34ee3a29cecefaaa8408058280bfeba5c094410f0e6d89eb72b6154671a7791d4af677be8e4714723b94f051cadb8a7a4631863f1578556d05695829fbc455ce086da99ae7fe4c6c3b7e03}
\pessHexLine{191d369b82ab3ce9e09df236057cec10f0a73d63ab5012f02315051a3f1ec1633c605287c7662f6fc4dc21c8dfbef8d68f0e7efed8980ebd89a4843d66e656e22ca1e575b3cb5004a600011898a3e17adef40bf6b25f42e71bd95bcc12b1f402d3d8c192795e208337bd5d1f18fc7ac82ad3752dfef096c34770d88fcf76b7a336ccb19e5bb96a713402e25df890cf29ebaaa5d24f29b3a9b807044b4e9d417c}
\pessHexLine{09adb8090e8cdea5f582bb39eed546add60eaaca9fa4151a698e3cced24bdc08e304f2e01820173d958dc47248136118e62286566c11513fb77937d124699a1d23efc706ca3f9cf9323a6d7bb3555bdac4f0ec7d4e0f052cf9208c878771d70af322ce34393b1d854f8097c90d433c1e021dd163da32985f42e091d2609c1be50990067c527e60047e26d98b0f1f31a1148f3a3c7fa09b394899339d2d3cefc1}
\pessHexLine{d8202a14011ae7300beac6d5fc9f5cba5018a0663b6227e1d28506bd87315ee53b53e0785c39614c28395584366df16812c78f58e47dec9ced26ef9461c53ef95866e69bbd084d8039b4b2ad23175fe5f192202fa1b714e561347c270550cebe47ba66f1013c9292e7bc5b90b4c2d9c83d790c39051666070595af32410bb48551b3fecce02bb1d9207029dfb9453bd3619b952ff1c71aab099694964299faef}
\pessHexLine{ca5c9815294771ec4982b793b957bc35f5a10ec2f1f1c82a8e7dd310eeb8deb57225c6f872a141fdf9aaf9c1513e09b3af7d41d619908b08ef1ed2c838458d1de7ce603587596dd5abc30a3b893158b9ee82eff34c341d594a684622daac03e5c09d0caa433ffa7f74d1bbe293454eefea87a4378d76fb6a8666f761150d42a77bcd36e9470d373ea2b4624779e00432c7a1a8c710a7a7199c6f3a03744397fc}
\pessHexLine{1803766e849baff14a8019704d256f26b3507b663b7e1ee9ae71f2ade06bdf76e3604acf2f5e94efccd20f49dc8887d78ea7f265cfb7e5a3f70e0e8ff8a0314282d707307cab0c6caaa86dae47e729f8a21c0e326a64b85bc2b2d750d3fcfdc96820d934088d257aed144e16bbd8cb118b6e236dc9865009e617267a0fc1d192be7d8d15b36e2bb34ee39e34162b3155e738c73c464e011665538d404c979498}
\pessHexLine{c444cb1b2ce6c19e34b5f4fa733a648fb22a37c34d2a1959f0e3860f12ba29197f37b5e5106ec6e7df61cc11b0817b7a0761842cff34fcfe817c96e4f8703b6ea4a3f7374986700afb3997490ce41825d4da502753911fd319e3673f3e14cebfbd4455952f88f17035408348e4e4d19ed0b6843abfcea0167d6889d451e9f25577cb1abfd1b240496f2f317bd9cb38cbb0fcfd29f10eacbda9fe527a08f54777}
\pessHexLine{009d52784f7f621446ae69c4e0f8ca690e6e9bf6fc4dd3d081fdc78c24d43f1cf0bd88486aa88f803859c83e1414a70a1acaae5ab119921e991695eddb7b41e5df4bf6007947dc720f5c1166fd18f0f09cf2a00c115dc6515958dbcd2f8fe3ed445b7b4890f35928861eec507026b19f11f98c5a4e6f08a6b7f39e71f139e9b381e1bd1ce241f50ade3788e942c7b7d16067b46b5c8e8a13d52290dda75e9c7a}
\pessHexLine{cd7838ffeddfd786dbe8690feccfd348342a6923327e153c3d4e3f54b1f9537a0331e036ea21ee13c4a96930d2fd29a449e07d9b080b0fd788fc748322b5cefb27599ea88fdd74507cd211365aa542747005b19c19f43826f522bc0fe217ffbae38f58ff03504b030414000000080000002100937aa85a870200007605000025000000416e616c797369732f436f6e6372657465416c6c6f6361746f72427564}
\pessHexLine{6765742e6c65616e95544d8fd33010bde7570c279c42d30fb10856eca154487058b4d22271582d911b4f536b1d3bb59d76b3672efc008edcf865fb4b9838495bb6e540a5a8fe18cf7b6ffcc6b2288df530d35cd54eba646e7466d1e34c2993716f6c24db888fd2d14c665c259746548adbafc6debdaf448ebe8ff9a43de6d86c383fe70ea368347c06735ef24cfa1acc12fc0ac1f102616bac006e5173e03e2c}
\pessHexLine{4b5d561e842c503b69b483caa18045dd6c46142d35b735450508e05a40d1f20067d406ad4b085f7ac9957ce09e3234091c184d60567a84928e65a85402c351a48984235e08571faeaf4fc83625ea03416216b8760b572b5277898521465746d5da14841b45dc7b2b171581dd347914486b5154995c28bc8565a5d435e5e6391e1e1a0d87f0850ac05b6c129df51523987dc9f0be2431ba5108a837a88822b401}
\pessHexLine{515f96b614cf5d53df3b58984a8b2097628cc5a22f5fba43601acee1f1fbcf18ce23a01fdbedb41bbf6278fcf11ba667af078c9d1490e08608edd3844383e937c6a66f26fd548f26e3f198762fe84609c86ee1a6477a099fb94f32ee7c5a54ea60569aedc1cc2c69784b67a9ae59e09a066aff430b06c0484af8eb964ef26c88060800a2942a6c981183541bad31a785a507f6d4ee89a8b99059babb1c1d03db}
\pessHexLine{f16f8f421a77dc2fe80be5002b75beb7c1dfaedeb9c2f57dc28b852417ec3ba5e92be91d04a7a1884a8b4b799f8464a1a986dc5a5e83429dfb1548cab4704d86a535459bb2ba974a36edb5bbfd63eb74bc0eacb3ee8bcb56cd700cef607dec2376f45c24bd04b64e94c9a72f26717c60b6aef08cb1c978fa6a707cbc15b8bfead38d15b70ed8633c71680703bd8e6085b7dd70343deb3c700cefc88028d2d061}
\pessHexLine{2791610dab7514213d51ff785cfe00504b030414000000080000002100f38c54ae840a0000ef23000025000000416e616c797369732f436f6e6372657465416c6c6f6361746f724368617267652e6c65616eb55a5b6fdcc6157ee7af983e956b496b5b828b56a88a2af6060e10a78eedc24005653d4bce2e07226728ce50d2c628d087a0485f0bf4b1c84b80b67f4bbfa4dfdc785bae24cb0a1c5b14393c73ae}
\pessHexLine{dff9ce30bc2865a5c9b1a0f95a71357d2e455231cd8ef35c2654cb6a26d25272a1a3e8f1deafc83bce08254946ab154b89ac522e68b526052b247e94955cf29c112d89ce1851b460245b2f2a9e928c2b6d96501571adf00255750511155375aea7e41dd637e2f0c86d41122a84d484e69a5556e6920bae5904d165ce76c925d78229b54b04d5fc829115d50cbf9dd70bb38bac4822335631a1f7bc8a3449b07e}
\pessHexLine{4af61e4702eaa992268cbc9ebd7dbb69f973ab42244b26c84b6bc5ec8a25b5e65290af84662b56bd87cac7104fc9c6db5124704b1665ade9023e512c316f46d105adb8bdf3f1981c9277eb92fd95c4335cb6d28f27c6db7bd629ec4a57b4758df70b1529c98dc1977802236b0127558c2ca4ce081729bb826f176be3b248567c859773880a1bf86838b72734cfe15d559765ce99b26e764b21c3cacf590a63ad}
\pessHexLine{d352b6343eb41bc64ab352393da0fef4a58ff1f5dfff49ae7ff8d7a46f13393c8a08b9fee9bfb3e9329797bbcb1a7a90a33fe026c10e9ad40a628e20a756142666f601d6e3fe34c9a9521c9afea9543b6edb6cd73c70719f5d20c4cadeb0de7ec368ea7ea58979fe05f74f1122ca054bdfb00486a91dab7b76fdd3fff05f14fdf144f1a23c351e90152b82a173596b84919c7c893a40bcc8f1293979c1129e9a}
\pessHexLine{bd66e7e6f7db7d61cd8983ef66a47d6132f51b18e3fd251c512df3ed2ab9bab97ddb38ebdebf450d1397a9979c596dfa7782524365902467f756658b2e3e0926532bfc0825d2bf15b2c028b55843142a43e07177dd58d6ec741774b3a7f7a0cd226c3d87f45a2c659e923f9b05767fdc93055bd1516fe0b55fca1d830c1e78663cbfb706eebca642d7c52fa66cd7bf034d7b8fae7ffc8f157807916d410f0476}
\pessHexLine{1e7c82b85ea0b76440c83076853d0c22c197bbfeafc50d83d5c7684d570e30cf48817ae1064d2b52d2b542cb541a72f716eb3d7b31d6eae8123d2e3a63956039da6299a33315f0ce14a2152b6985d606a417100073ac5883d4a61f72803bb56de8b2427774ed6d18eb05fe4def10e933eca6eb124fedef1fdfdbab7fa34959d3cc4b687b675f5871ef272e111279c14c3bc7d21fff066826a13aaffff133397b}
\pessHexLine{b459bc668b5bd0a8dd258ecf769e1e4289c9a3f7cdab3e2880e44ada66515d92931e2275c591ec144b327a617ca880af103a50ca6eb0e31d94d9df8cfa21931a15b6bce8bde6d5f27b39a71f920da9c6a62d6e39347e770b21ed1baaa709557a9eb3695156adab33e7fab256d9dc2c2054bbedec6d919bfce2600352e46b72629f9c7a2f3532696aefb9c4367e99826c0880171e6043f39cc44866736d7ec8e5}
\pessHexLine{1cac46b0156e2cb5cf880c49a33279499ec0aed87be3a9611fa55448ce0baed793095afc1cf5d261360d0704c342728324208d9dc30cbdf99e21ae0d7d73bc8dac6ad401b81733f98e622935c8e68a21d72bc30533744f5853e27d2e5628bbdc9656cac0e152886968a869e30d9ff9d6a1e06bcf5e63cb1d0f0385c1edd2731797dae3a003db171e7bb6e0c8d1934d002ec7f6bcbd46a5a9c381da336264849a}
\pessHexLine{1ada345a62c4ed7a44e4590031c12e912e1e54f8f781015ab89182a10f724de4b2e5f78e1b82d75baed9745c8b8306baac158b7ab964868cbbd4b5c494abf02eae6cd85bcaeab535f3412d7ead1ca88244ea8cea96bc7640aea43cbd73e31d829503a1dbbba82ddb2d34e4c1fab9c386bb70a2003503dc03f1eda260b7be3d704411aac1fcbd79f0b975406ac8bd9b91fc4cf4565775a251d8e4354561bf9269}
\pessHexLine{8d2a24fea705f51a61d79b3394bff13aa38abdb2e35a4ff09b5abc614aa261624879c18442dd0977719cafa401bbe26b7ab931abdd38d8bd96f95ac802c9be655eb3ab9e87b48e80d073595ab905bd7ac968a5178ca28a9e3d7bf2e4c9e03162fa02109591033c8ca8d6155f60aa222746919cf00ae1a8138eed4e3185c1d340ca60ed979457af9019535440c7794a3fa7668ea905e23a5caa79c15a8336df1a}
\pessHexLine{3c5fd679fe16fe405275ee96150393e9dce06e175238710e29e054c5aa0b3775376cc617f452ba611d169d794a640709f2151cb5e450078f2a1d3524c6204b1773a80b15dce84654a00e6416262852a4f6e500a1caec1699bcdf5bb8ed5cfc0a64bba14fb6978422dbab6c951985a1260686146d72d53402a7af4fcfce78de1dfc62d1c0f470681f9b77db428ec3c04b0ef6b7747e8c29444cdccab959d92485}
\pessHexLine{68fa26c0928b0b79e60775ef62471b95c34813103ff287d87161864ad81b25b4aafc94cfab36728e3e7a2a1a90d6027c736ad0baa9e2094b7df2918fde2120881457701511ddc1c130492db5a1a83b4f7fbfff9d9838cff49c2d481c54a504af00439837f92d5f217221fb9c250a06b3d29a6aefd76acfd21c5a2c38734721b02645ba0bb5a97980a48ee6e721a827dfb0bf18e2717eba69cecfc19cf36d66c4}
\pessHexLine{4181d855d1d74cac50fee7a03f7130e0bc6761d3c0ba3e0d070ef771adeb3afd10990d3b870cf118c4f4d6745b4b4fd46ed7dcddfef9c8ae8fe09c754c3c1d9ae89d3f62e2fd62d0b5f755cfc55d8bc70074b86cd368ffd68d46fbb01aa3fb6643c48519d95a8ad20a71f3c93d10a699c61ab301b5c391cccc1b83ea9af5c6a98383304779c409a69bb326ea27869ed1ed182297b8c47c67087f7cb0efd9fed1}
\pessHexLine{c181e16e02203d1775714a6a0560b54af6e7cf19806d14df808aa06e1d9d9c6dedda8df961fc64d41d039991bb999597603f100540eb62631400c7c60243039a90f027d1987bb8ed6c6ea8c3605ea05ba896f586e5c66d1f3608c6345442b0ef83ed421f8279ce171ffa0cb607002e3f1eb4fc9bf88781165910ef3ffb0de6d99b79c4945d600bd18ea58ff6bf8be3fddffa71583c7e0ae633998c26941d82fd}
\pessHexLine{b9c108c26f2af5800a75667153d2e3e8649e3a7a1cb77cd4630418f25ccbb921cace85fbf8f3b4e1d39b053ddac5acf96dd6bad4b2b3ee4872b55f543c943589667a77afd7952d430bf36dc2764d158e246440a9262147722f20f330f73e0397cdb17e61e2d06f873761f6689ac6f12d5cd6a544d14989f8dcfe4462fcce5e3cde7fd6cdd1a65317932dd93ad6af37b5bba366433e709ba283dcddd6643ad9bb}
\pessHexLine{a146277bcfef98bf9f4a5f06a96d91317c1bec7c6c426ebbaf719e947632d77ea8f3c7561b873edd8f75e330198e4fee8d94c3639211e06c80c1afc5183a85d21b703448a3d09a873b8c00c4276ff0a080d64d89e1b1d4dcffb1c67402dda7e4bdd981e64a9a7237d32153fd69c47f96355036166877046e5f813275338b123b263723c8386a8da4c26700d7785e0cb06aa4e8ac85b715ff1d3365b4e23e7bcb}
\pessHexLine{070794fd4fcd9e325bdbb394c139a3cb228cb7e1e80fd0c168923588327eeed7c7b054dd87556f3bbadb24d1f7fc0cd7f2dce6539cf1c6cc98e7cf3abaff3b85ff96634e2ae00f73b669da3a35e5802c3427dbde2751e3407b5842166c09b7b8b9389cae8723ef054311aaeddeb3db3c98f33a16bb13cd1b7cd93bcdf49f7137de1f1ca4e8e1418abeeb41ca60e3f10f47266d3b5f8ca801885606346ab7e954}
\pessHexLine{d616dd4384b1f9747f0741448118bc43209fb33c878ca62ec3d2b9fb90d72d483381b94f3273e069a6c974da7e83bef940b73da8fd3f504b030414000000080000002100f7e207c410060000621500002d000000416e616c797369732f436f6e6372657465416c6c6f6361746f72436f7272656374696f6e526561642e6c65616ecd58db6e1b37107ddfaf983e5542a44d9c47370ee05c8a144852d50e102081}
\pessHexLine{a150bbb312e15d7243727d49e0b7a2685f0b14fd8100fd84beb77fe22fe90cb95caf2c2917c3291c38b676399ceb99c3a164556be3605789f2d44a9b3ed42a33e870b72c75269c368f260f1a59e6890c824fa4a597321365fa83723847b3d7a83db4ba3119daa75a1f36f566d967286c6330df439127c9edf137c09fc02d8c6ee60b9869b7a00704a38fc7efd068c874a31c0895836d8a429e80334259e9a456}
\pessHexLine{1674e18585412512a9fc8336b954c29cd24e633063c1b113b312a1f4bea5f082a4f0845c936a0e5929ac650f49b14436941c4ba7d05ac816981d921a659b0a8357e81aa330efe98646650ba1e698a730be9d2851a1ad45863079bcbfbf9acc87dd469f015da3824d195f5da037940d72fbb1ca74ceeec7178fe45c3a0b3df5421d06f56baa14df3d211f4aa9706264c5299bc823ed763392b049a2c8baaeea26}
\pessHexLine{24cf06b54972248cf46fde2ba8601bce7ffee30c5e3fc7575cadeaa0b76e9d7048122b61a4fb7e459dc1fbdc92c053aa050cc2ef49c9c9ab86c3b324c9b1a0948bfca52454bcdf25c917a7359ec16046e971f4f8c0ff0d761c9a8a0a5fd2aa3ed977585bc8ed7008038356e60d3bf2ea99ce497502f46f90891a084a872104922ba4927611dda17770fecbeff063edabbc0bfffe19e4b62fbf82ed1dd2582239}
\pessHexLine{421f83378fdf36f288d23328446971d4ba306ce502a649362032441162ba03968464d1ca9cfff601d8d1f35fff0acede6b17088dcac7c1faa8218ed1b0c2b70d9ad3be3eebb785888358ba95ce24b5d3a06814cc18343bf7bbe007b530165f520f71f6fcf230dde29f51bbfbeead2d0e03292c1810447044cf09b9a30d565db5a647a2a494df989a75a99af912614968e60007c433de66ba05adcd60a9835d70}
\pessHexLine{3bfad339100cf3b61dbfc1d76c965af90ed715ad5de1aa51d6f084809e23b5303ed4969d5a8adf6f1af64cf86473aed9f9d9e917a2edb3425e8823ea71ae0fb9ea0471f74e30608a322e2f98a9b7d78396c4db18a38b7153495bee500a96424c4b5473b7b8b5c5e2cf854b6d9365d35a5b98faad960e10d0aa3c85d73d73a35c3a9ce2db69898523cd075eb6518526b29cc518393ebf608ee175e447ce73ca74}
\pessHexLine{264b9ceac611ad85dd7822b2368e54cc0d1239861ef4dec7ce82c186ceea2360b064ac51bcce18f2355e0f754a9a2f474c7a547991c4952082de368611d5ecfab210829cced6454962e19cfbf2def83f3a2359c24cf49083e3f819b9fcd9d6a5745359583866ff89a4644eaffff9db4bb1f5405c07974178e1d24197d4808df09c094bc0b94600dcfbee7edb7aec1c7d486a238f3c675ea6da7020dc2caafd6c}
\pessHexLine{8cdcf598a073e6a92704f2e9d605fa3754d4573164c63729af79ae5a83dfc1c708b2c5537ab7ab69cccd34f0d3010817d4f7ba84e94ae439894cf98f91f3452b045bc12b5de15cf0743bf6b366d5cebce1e8263a91ed6c49af66585035c1e38b803302618106d937315e86ce9b3461357177abce86cc04c385d1d5f2f4eb67623f92c629ea7a704158d5b68782a13f50e8c59e3e1ef66063e0051cc24f1d7cc2}
\pessHexLine{40c04f1f7a33d433610f27429aa551ea53d8f1e06a07dee00e7b100d7a43c390fdef6964c623c284df38a2cc6665e3e766a180f86fac8bb1f1a416d6bbcbc478267c79c2e19384b9dffaf5eee690a3b26de5d07c6b5b74f46e06e47843a70ad7a0dfb4ed6c7483aa71a5e9e852752e0ab1623454a47f50f6d1dddb7999ed376b8a0c915fa28848f8cb73e8a86faf63908e633d547e5461c019073af511f2ad93}
\pessHexLine{08a0622f79fa0a37d0b1471baf170c2f912d00f93ac6dd2cd7943b28bc69e5be5a0d37d075af69db70d3740dffb5bd02762198bffc8d9a8d842ef3e9e6e1849048ab54207f485397271dabf91e1bcb707b0d37768bc2648b25a68b5f327cb5a4d7ed7d791b2606e9ca84f970cd89799d94b7e6eb9334ef536074a94f7f4bc92756d24c8591a9c63e7bfec48cdf7184925851618fc6122e4b9f00fd7ae036ee0e}
\pessHexLine{df00867f93113a1069c52e3541f4e02bf3de556a7225e2ebd0b5ae79a2179de155f25b574a5f861e1b46351b19f1934c18d56f60c48f3ab18622578af97559edcac5bc7a85be88da50e5fcfff3bee4fb0f504b0304140000000800000021007e4727a05a050000eb1000002c000000416e616c797369732f436f6e6372657465416c6c6f6361746f72436f756e7465724672616d65732e6c65616ec557cd6edb}
\pessHexLine{4610beeb29a637129599e656a4700bd74e90006960d83dd53084353992b659eed2bb4b2b52d05b2f7d809e73e9a17d2d3f49bfdd2569c996aca440520389cdd9f9d999f9e61b52d68db19e8eb4504b275d716c7469d9f39152a614ded863d36acfd68de43ecd13d68ef7abfdc4c2b596abd1e8c9c15774aa44c97465fc9c44e95ba1a8e2d2546ca94c81c98b2bc58e84273f679a5aa33d99697cb02cca393c19}
\pessHexLine{5b492decf2a0e6dad8259444cdaea09fe72c2dc17770c74a3958d4426a123742aae097a6c6922badf0e5bca08327231d2c9b70a7d3e7e7e73bcbf12246189986353dd0a19d45a457f835637bd6ea3376a6b5250fb2972c2a2535ffd85633f6c97577743a178e7f4ab99dca1be38f4a183ac4b1964b2f8d4e82d14823b2a99b36168d5c3a1c39f613d3843fa916ef10c8fa2b16ded1d36fe2cf3d85332e4fb841}
\pessHexLine{47be0d6768d341a824bc29f8e30a1d42a309f9d4a87a6858fa13a984a6f03b3492fcc2f49df373f44e581e2dacf41e5949ed7138972e48b548edeabbd588a532a222199ae5d12c0484017cc6fe543c4df16307e8bda66774fbfb9fbfd1fb05cbd91c393da3d7d2f924cc84ad2138c2ff9a3a857c44f8c91407d34e56e06986846ffff82b14e035ce748ee3732f3c17677cdd325cc2e090ae96b057ec69e1c223}
\pessHexLine{02140bd789cc2032bde838487a3c9cc8d80f20b5a8c55b0e2e60925951c9d6e1a9bb461e5d54c8426800313c34c239003df95ce166c7c5397b2ff56c08897a0269cbe269f134e9bd82da1bfe85ada1ac3655ab10e3e2925641a3b8112a8f572bb86efcf20d07f96e3bdcf4be5d77b46e494d381a14219c8b1ba65f0d1a188add27f8b5192a7e78bf057d89891ca84490d16a49170b3746a9c6b1b59de6443418}
\pessHexLine{91ea925a8732802ef4cc1ed9d9ba4aac8b6b94f4fd55160af7c850853b94e4fda5165b61902e142fd3dd65fd0e5aaa31bd11be58a15c13515597df91a97926fa8095ac6387620d6055782bb443b134342c4f816f405eda1e63997e7608e8656f9f1d6e27d802391d472ec31f50ace44cfad858f4a8b913246c351dda3b529d2c6485fc74a7be50f9c3a36418ee9dd30f1398a3ce483b0b5922c189e290276591}
\pessHexLine{50c393124bd37a9ae4db64794a186e5a3d35aaa27d59c5e17e1dcd6154add5bdc74033a6d5988e2f719c4a3d02ed18307bb29d38b9faecc490ad71507005b5bc88810fe923fa161061a72a71eb51da7b27a777dca72393d6dda6044e4a73c37639c649c5ef20012283466365cda381988d4eb40a95b28d6c2e749596ab42ea0ea372676bd9c9aae57edf0eecda474dc9655d1dd1dc048cb5c1a1ec7a380c9cd4}
\pessHexLine{6dab7ec19f87dddcaac09f25363480b559e12d6cf029fcfb806ba23014241c9cd742a9e1068d0db0de42b44de7a1b1d8b7d62f1f65c02632dfed87bfc328d4ad9a689eaca2124a1aa198a70b14ddc1ed877f1ea5e2471da22fb2e2ad1ebf38957d2251f50828e2664fa84fe8b9a6d5e7e3ac30845f84b2b6e5a7cc622b6b355b78aa1fb14455ffeb8825f5cd99d777cd7a9cd81eedf326c7555558d277ef873d}
\pessHexLine{d535a021b637e1055f29423ae5dbe10d337aa510dc4576daa4f9ee7d27d6d0dd2be24605e7614ebac2452a7e01183fef29b2b0ad8e19e7c5cbe4717b09b7172edb4df62ed5719ee35dafa16c8a3081f90fbfdfbd3cf29c0ea35f78dee1d8a6f1db74be4193a95b3d5346245edc2dc631ed713cbeef2d7d1c8de945abe3db6b113e3026d81497ffa9b5c352dbd5dd61381e6bf0ce29b9e868f6fa3235685ee1e4}
\pessHexLine{3eefc75eae6d81ec0adf67d5e07f1d303dc4373183610f0f03d8e761cbc2c51e0ced1bc36cf78421e2193e10dd83901b005b45787dc4343f8ab421e826d8b686dd0bbd0dae1bd3fe609f04407c00847f1ff5b1fe2f504b03041400000008000000210031a1fbbdd2070000241c000027000000416e616c797369732f436f6e6372657465416c6c6f6361746f72436f756e746572732e6c65616eed59cd6e24b7}
\pessHexLine{11bef753544eea598dda914e811c1950d61bc0c0c6102403012c080d76374743a987ec25399a9d38b91986936300c3475f7c489e236fa227c9c762ff4c8f34d23ad904eb20076b67c862b158df577f63b5688cf574aa45bd76ca652f8d2eadf4f2b4ae4d29bcb149f2d1c12fe8ac16a5243f97646ca5b4b06baa64692a69f71c89d22f454da55934aa96153e2cb59796ac5939529a8f092bb5c8922ff011cb07}
\pessHexLine{c5fac04aa7aa2576aa0a1f21e858d089850c870ae3e754a9d22bc3d7dd4aab65ed323af828d190714db0e8ecd5c5c5439b5f46035c621aa9e9c1367d86dd6b697f8fb79c06bbba85b3b970f2777261705fbb74bed4e7d299a52d65af0eca95be3e5d7ab380ba61e5958647f06fbff0a9ba56dee1abb5921f722ef46d926818045f2dbd286a3c386e25c99db08a57be6ae898eebffeee4f74f9b9fc525a43cd55}
\pessHexLine{92547246f1445a3908bc56ce531aff46789ac964d26f9c9b15a5472f9ab0749210a58c46e526d9617648c7c7a385a3a8be9475ed9e530fc3a091d2684b385f4b7dede72ff8b6240188c6ca455496cb37cfe98b9742063a0be55fb3327cdf3f9c4495e1b6628d27ccc59d8ce40a4b2ddd727e463a767906f417a0694d69737c127cb02d5098b7175e36ec00a8b62bbaec96f2f89e2b123ede867da7160d195daf}
\pessHexLine{e992ed9d4628a6fcacd60179693436823dd39e022f0df63b53cdd203f569d47ab5ed2a08d4620d9977f6d8fd9f7fa4aa0934e6af9d9fc2633aef4fa1ace9f432d85790906f11b3f4b908a6e708c0dcaaebb9a79cf224310be537888758440638a036a668a52a3f77219ee94ed4aaa219028a233c66812af8976a58edc8cc6218773923e983f88b2e2590a89d21240069ef24d4221c1a61851ff2c24cc9ba0a19}
\pessHexLine{418a724e2be8e21cd0f9ae4d4339db45a98e0c05e06085e9dd189780131656ae056cdf749fd8930bf116e4230d17c345440319d321824f4b2402975531b2e31dcd64ff903504e37e13d6f5088b94a55b5a0d8722144c6a44be9f2fa45725ec3b7af18885ed0dbf7a916a0446544f4b3d33f04d6b38e80ad98fc92ce4b5e8411e5467de0a8d50d980bd9633467d9230c69cc0248350e3b9e3541e2e0cff085d91}
\pessHexLine{f301212cf007c623e48f46ac6b232afa4a7709ec4926a711b3631a87fd962b3b387e0b0aa41df52774ffcd5f29309f7d0d815afa8e82704e979cb0315b6a5274f2092b09524a57f22dde76cc2ae3998e07fff83eded3e59d99d267d654587bf566a9ee32b75e2c48f5aa823f20d5eab81e9467879b32f902443d66e9fb6fbfed8d0b47397fe0208b84f80bc764c421d5c727783e8e5d766a8fae284db722fa88}
\pessHexLine{1577d7f49293166f76f26448f0cf60a25abf3cc8efd8bbe9f6dabab28d0903b1e532689cde6c95855ce99b104e77cfd5b208fc5273e8659f0da718d49b5da68e613cf924be1b37a91bd43efc397adcd6acb72bbacb85d8dc207330f54137915d703000a8a7dec22f7957c2a3349b4018043f6cd91fe5fb52a0f1517ecd81b1db9af83e97354b3727569776d1590d9c08417f2e0556661622218d2badbc4262ff}
\pessHexLine{0322a499a3272cb9b58b694085bf48fb741d50e0048392886389d4de2ac9299f8b416da1764d77d22a24f0369184de48746dd3288b07e93cb8bbfa80fd1d75fe9400892752e691eb1dcf784cb2f066bc31d372f532f073074a31c098bd74839765c1ff27ac39e81eace0f433b9bcb9ea8b4f5b1fc2f56d2962dff1cd39aebd1a7736edd5530e97699b857246794a43fecb45d3d4ebf8f72a72e8cc3480b09668}
\pessHexLine{9fdb2ebe9125802f512080ef50470a8078cb2504b53d6c45f14a78012ea082ad84a3000215128d05e8189766aac664b1451956f0c1b386d28041e445147d9e18fcb2567a54b0639f966593963e41f50904fb2f1cf61dcad1f9b9e508773b098673c968fcd87b307fec7540a3e604c0fcca509c6136c0652abad0870411641434eac807826a61314a219d801fc9cc627acbe8a2449787868e512f646df435b860}
\pessHexLine{201bfb8d25b285e4a970332375dd61bdde683a943d1b1a8fdb9e07e2892a573cbeb7d77340ac4604108fe15f8c658a873251573e038bbbb65db4442958f6b6aba2b78f3634a13fbbc0c379de89c7db1d26c278abd838f429022aec7460a3cf5e6d9edcde2fa8586df74a6a46210a14279c5ff7b6ec0f570366dd26226ebf8af631bdd9f77ff98e1746d6a2e85e2c17e396eafe87bff13dd3f9fd0f7f6f552e98}
\pessHexLine{1f50ba4207dbaefd9150a36bbe20d4f5fea9e1c3a6888d570699e1bdfc293658b593f4cbaefef1ecc19c5d04f2755cdba63553545551d2b5f46da79f04194984d6cbc60a08daf20f191b3f6030fb47ac3d976f9688d10f94b5cf9036e698ee093cf000c4dbe966380a1c8049b811ca02b07df20e5271faf8193e7e68015a81bed4ef7c3ca590cf4ae1fceb57f1fb380a28c517a6b60a8f1d072e4272f413c89c}
\pessHexLine{7f7fd9a960dbb83e0adb95223411cabdf6dbd5bfb77d1ac44338e6d1e229cda7a0b297b9b74b1977a5174f3405239c6328fe0f005dbc3fa0ed36d02103ff14a0ed8701743f42c00d5dc2ec678999b200709454fb09821b83600a16db96607b1ed89124e28f0f4ff5782d4d7e1e1cebba48cea7dc49debed3e0219e9b3b4249aefa3abf83afe35f4582e8bb26aa389688762ae91a5a7ec5307486fbfb4987f746}
\pessHexLine{d30e9bc73777734d3fd188c7069aaaa7f1a3f3cc74a82bef6db4d9c56d274ba3ab7f93dc8f64c6ffb39be12f76b07befbf436fdbd2bbf84fd1bbf8d7e9cda4792ffc96ba0aff3df77fd1fe09504b0304140000000800000021008c0e1262750c00005f2a000026000000416e616c797369732f436f6e6372657465416c6c6f6361746f7244504275696c642e6c65616ecd5a4b8fdbc811beeb57544e213d1ced}
\pessHexLine{8c2f09c63b6bf8152480b131c6d92c1043e0b6c896d46389e490d468661f400e41b0b9250172de4b8024bf20f7fc94f925a94777b32951f3b09320066c4b647575bdebeb6a995555d62d3c2bd4f2ba31cdf8455964b56ef5b3e5b2cc545bd65f14b52ade8f469f1cfe089eafcd328776a1a159cf66e60a5ebe81dcd43a6b97d7600a7e53d6b929547d0daad6851ac32b952da0d01ba84bfcab55de8c4cdb4055}
\pessHexLine{eb5c67ba69ca1ad68d29e680fc747eb83179bb0095e735bed34d029b85596a50cb2568552f8dae8951839c56ca142375a9cc524d9162868c9af5b4d1176b5db44042037eac8d6ec670f8c9a8502bdd542ad3f0e6d5dbb7bb7abe7cc3da8dca4a17b0f3167e51b47aaeeb2f51bd67a41892ac8b16e57eb66ecb159214fec9996eca759d6961d564f85f0ecfcdfc9795ae8957331a15c8bf5c55eb96456fd080a6}
\pessHexLine{2c468d6ed3b2a28fb052573f477ddba95668ac9f1ed19fadf7673a7ba92b34d64fe8dda8aacda56a35e47a86c69969141275fde6024ee0e6777ff90e229565488e5f7f869eba809bdfff199e97e5328608773881d7a669217adbea0a2ee27804f82732961a29c64b5dccdbc5c1718c0bce1d9758b8c3c9292e8822d289bd255bb54d3c3e869313187af1381ecf75cbfbdcfcf07733be54cb04a6d7d09855a5a0}
\pessHexLine{2c30a2de914c76e3342b8b26b17c520a81898d1b3336cdebf6e6877fc0b79f114b38ef8c81015962a49041d205c6de07dba3af334bdd19d96b0547700ea783ea1ebf3b9fa099a09e2d87c5b319753f01f1a195ec23bd37ac49d49e9ca0d068da669d65acd390b606dfa04ad36be49229cc5630f88935fce4f0109eabecfd46d53990ebda7acd410e0d66005252a9d0abaabd76a564666a74369c6195f85ad7a5}
\pessHexLine{2d27a3b23673ac274bca6f66668a5c5fb1df85c952a1e69bdab42d261bc605273b2581ad21f00d19cfd9b491b2c4f6230f14688fa96113228135dcd25c6a7c20058cbf9c42c31f0e9818cdf8882cef0d6c1f6e67067d08983853a1294da129ea43a6879c02c8f8e09c73e1698a214dd41b78475413fcacaa0ad3e273854981956096da7f3544f40c15a627fc9f9e611e7062401a5b2e8e4661d1cd128ca73fd2}
\pessHexLine{13f270ba5a2f89bfbe52590b9e97ee78f10648450fe93ff4caa245bb469e05bee060b14fa624d6781ca351d2d148dcbfae35b79076db27a1371e96969b0546254adef07acf079f5827f28b6d278609f1e80289297e74e3c9ed575a201f0796702b131decb7748a0d20c747f2eae60f7f85c78ffc3a5ea4e6b5e67d6ebeff2da54f82daf38eb40475b721db587dfc62d10617c43105c7fe7c14535053717b8821}
\pessHexLine{45f304c2ddf0f918d3b67dfd0a23f8ba0bb42750aef45c61fac76c02a636fd0e4359f76bb55ceb9e2bbf095c89dff6b812dfecbaf23b493ddc039bed890d9326a8a07bbb0e2f190f9b31781718539eb2498f9c49778bb25731d517ff3b2d4f02d30a19f693d9baa022fcd9dece12fbe282a4faaae540906cb6f6b19147fa8e5b04470d44be297611741e6f01897273c6c11cb4a5b0f9b0076ebeff1378df6044}
\pessHexLine{47664654e73053cb46c75885de6240915d0b38068dcfe0283ef054581af611c503adb2dca49c5f545ff649d5c9ddda34bcf0065a17b31241aca3e0d6b5ccd82f2913933a69a0ce63db1b88033e431086e56d25f56ee57c93927708bd544bd3c2a74f3e0b3e21ce35b98eed16a7c4fcd4211da9ca5451d1b3ab8934ce17cec9087a6d7764ccbb3118bc1e5f6ff0932b5c0aeb0e5b650cbf220c8ee8692455285f}
\pessHexLine{d7d42c312674d150ffc58604b3ba5c71f344149ee99c08a42d86fd73ca60ff432ab5a08ac17a4d44d1701966e3670a21ba41545030ad63e4e99888347f4e4d5b8876d308977d0bef2609ea53aef008c1670a7610335c28cc7c7af563aaf822ccf6f6818f94059ab482d72f1164e6aa555b2589ce06bc908930ff10e3e7d89b31d0ad64e75bf1cd75579093a7e0d8c15d53f47eecb7b3a885ca71b56e16567a12}
\pessHexLine{a2d3e836d8f26eb2e30b6b53eede2e3f6c4c328b445ccdfb4d1c4eb4c0c512484f799a267094306c20e4468999ca53876100fef5cf7dac5309e1892333454be88f2b9857cd1ca1f806f539f2792c7f04115127c308f74fc51c149a0caae0533439ae939382a7ca16aa986b4b82acfd0b6e7ff61b1d295bc6b59e7155a28c9aea77d768c43fb798195cbb61a7e079f885c6eceedcc850da4b6015e2f8b07693ad}
\pessHexLine{12319c5d3f89ed0aeadd56acc41f76264e058e616b79da2b91c84cb941b833953b4e21589fd7cfea39cb4096890401a47286efe48db73ce6a29ebb8e5d2395d6af319c987cb8b83537dd49ff04ee552a7a31211181d559ba5cdaa56d889fb7f0edcefb6da81b98d2e7a4ede2a7b65206f5c72b40fe638d1644c7ba3e11870e1f7027a05a583800d619847afa19ea811609e1ce2d952b0c0c0f7712b8fb0cd0f9}
\pessHexLine{b057efb2a2ed973bdc040d9c2d04aa445ba8250e11001cdc87967140a77246d314825efd224b720c9db1ed91b53b687b1348fee0ba2444742eec1331ed6672afcaee6b3a8bc1f53b30b413d98f29b2b2a6e158dfac1193e93a6dccd7da7ea358abf0e4bb75fe266c2a61cca133d00ec268e0c6e023e5febdc1eed64bb0d080b64e0e041e62998f8a331a15dcd15884296399830ed5b9f6b2d5620624b5e7b761}
\pessHexLine{59e565d217f60e59691b07183bd0d83be861bc5bc4d92f358132f6ac18f5e06c1b075cb770e29e7af10408deedeb9dd6aef6a08728e3692a801571df2515dda769ec0b37aebfabbdf50225ec68a1c55d6feb4562bfbdddbbc125414cf5bc34e94c756bef0b926ebbad6d9f1bb9c16d09edf32ff2e5e83ceeec45a9482d0efdf48033271bffbc0f561e6674e2e04773815501c2333dcf89a4c7c9b8663b83a9b8}
\pessHexLine{59f10348b50f54f942305c370ebd50bd39d6d0d4454843aa60935ba23db1bee341938f079a35791d27fbc3424e521f121864a37e60e0932e347a076c71ee1e6c14c44be8a86681a55facc4c564c74f763ad3c55030a3e9f7967bcade17dd4e8c4c2cc74f3a412ab9f8d039c8bb856a640bf44b8925850f9f74e5a22f359e45e96e87cea0b2319d20dd799db1516a5b5ef31f1bfcc9c1b0164874cff3642458f3}
\pessHexLine{046e3b4f9ef81e3be553e520bce37d991b5333e5f89ea343b8f9fe6f76c59e39215158afd2088f8684e10edb33aee05d506fe4697fc68552b123c2818f4ffe87a82cc186ed5a76b16d34d04ada5b02dde04ade0d4ca186c7505dd9ed21a91e4d4c9d5f42f68cd7830d33996ff034c3dd4a4a2df5171118d798535fb19a5ff989c7b22cdfafabdd09f5c70ffcac6107c79ac6cd97f60c38cd8c4e0fd8d53fed05}
\pessHexLine{2e4d1202e61f1a1c74f7962ce8f6cc0d42c14e27c4b25f343c7b0349733da71192688306a417d3ee96875d55435b622d6836f849f135ec88ae61afc7f079c9f7c097e8472c1ca6d9760771b3a4d621fced7fed0f3456dd769e88f826d98f0071fd9e2bf2f19aff7be683340ae389778c29708f4176906b75572759d574faffa4ab2c0f7c209c3ae9e976f71444ed20333b82a092ddcee73157c12e40fdada28b}
\pessHexLine{90b21e713fb5d3db80996c3fea70cb5dee4110e7bab31cda822be55b8750ee7ac7cd94b6c4eddd5cefbfa80e39525e1f1fecf03b38b61cc34194ccc1f22b5c1261d2da6592ba83f7bc2130f4773d5d45e58972100b26164469b1491f9c3bacc543ea3894a8512bbed9f4308acf17ef8744c23ee045fab8a2f5de15ab982c32da018e41e225906373429fcb3de662d21bf590f4d26a429de625fac37641dfb31e}
\pessHexLine{60421735eeaaa1bbaa6b99770fb2d9071874f2fdcef015d4f0901ae37ed3223f4f7945230c8a47f7e0a59913f879212d160bfc19a5ae29fa771185cd3a69a759bb461be59aa621b56044ba8eafcbf57c31f433a0d19b5a57aa56fc13008b913c8eac90856bddb48fa69f0cd9cd6a7448dd586a34f88888650a834dc3b4722982865d95e81a22f23b7358e19b76a15a7fb3e1eaad153d157c8abba6b221d6deca}
\pessHexLine{d5de779febdfd04f11aa89bda6c5173bee193b042be532efcab0fcfb6649bf39aae822dce3d56e86b2c3ee8545cae30c8fbf0d587c18c058d9c64159b4c06b498fbc1940b3bd021f3d7e54c583457e08fb49f6e97ac5bfbe88a6e515b51592c8e57fb455f3eed0850663e0d8a492d493e06a651fdb3d4b8289d830fe0ec73ff731b36f55bbe03cb4f22336e3bd3bdb7150872397712f30566d427f89e14b5ff7}
\pessHexLine{989a2744fc697c8c5db2cff961dd3554c237d8dc57cdd18785c17f25081e1a02e5b45518e0343f64e099c86528b7c6d31eb4da364eefe738dd4cb19b2bda8bab3d922470b7be4edaf0ac7427e3fea2ee4835f2b8652096d272dd56eb36e1dbe2047a14ae6709897441693862b2b005c94d32b7451ec06fc9c6be1f691406ffdef16bca7f03504b030414000000080000002100cc89393e610600007711000028}
\pessHexLine{000000416e616c797369732f436f6e6372657465416c6c6f6361746f724465636f64654c6f672e6c65616ead58cd6e1b3710beeb29a6b7d58fd7b6e014681a07909d046de0a4426ca487c016a85dca62b54baec95d4b721aa087a270af058a1e7329d0f639fa267e92ce90fb2fbb71d318b0b53b9c19ce7cfc6638b28813a553184916ad8d30fea19281e6291f45910a58aaf48966d2082ed34e677beb331885}
\pessHexLine{a1e6c66c4dd75bcc3d020b0295c954c87398f299d21c66224ab926c18c89888710f24085dcf89da72c9883c94cc26588f24b61440a6a29d18b84c2619069a3f40018048afc662c154a0e484525f4d849d939be8595844580a6599442a284c4cd7d38ce8200bdcdb20862661690b075a458883b459ab370dd99f2486188a98274ce016d62417e22b65659eac3d67647b2989b84051cc64f8f8f6fc52658f0f05b}
\pessHexLine{a51756add35198187c8d019c73fd2a93afb85199c6300ad978ce0c7fc163a5d785e82b0c2612921f64e1394f612c2e553ab2a137bce126e14873c90ac10bce4ca679781c30d9f6752466a981314bb83e103a9d876cdd9118bd8a932c65d38883e18145d2f074e22044945668afd3296768bcf760077f5aebaf78f08427e91c68b1d3b9645a586f6f4770000fe1649df0779d4ec867f01de64d687aeee8717104}
\pessHexLine{373ffd02df385f075df05606a547c220fbbac5933782bf7fab293ddcef00ac8c1fb304bc59266105fb8fd17490bb5d75bb6e3fcb24c2c8b41defc35e0f3d445c9ea7f34e07cf1a291a17014ef88a05e9fdc3c47000bc22bb220ad3b5118eb50afd196aeea3086eaeffb853db55c88bc2c62097c9a626cf95ffcd894ba9b787a6b5f429de7d98aed1cc88388137b9e58072a8369860c0836799b434f0891913c4}
\pessHexLine{7150391abc64a91f67d104d7e2d34de06cd19bff88dc5ecff3ca34eb275a9ea72fcc4b2579b748afefdd024bb1d8857deb16ee002093331585b54594614f39d7b08b4f4286994d9f4c9602d901f03d481151447a16d957544797a421e628b7db0558c406e6985d11363cfaf2710ef7fcd4bea8989fb30ab5904bc327791f84b70bb4bdf9f1d77708c16dc8a528f49e09090bbb82f06155340405a011b60c97b0}
\pessHexLine{3d5e357b2621f577a1df6f08864d12cdee26a10b313cc1de61502f2506b6d0a58af286bd45b7c4195bae56b8848fae9e6edeffe9352bcc6d39f47707d3758ed4cad4e9962ed504e9767af3fe2f57d216b2d7a48080c902b0b74b2ecee769492d8722d331e1887f25e40a79f3a837860a11d4f7e7f8867d98626ac2d55c1c76dba7685d9a09f5bd8f0acb9e453d3b52bbf9f9778475e38a79426a3e2a1cf22872}
\pessHexLine{9a2d72d71d3588ae97f0c626e56a65c212ba75077511a5bb2138455bd48dd6507480884fdcc72cadf6fd50a836ae237b99a251688f5cc98822cf6b830e39ce6fb13c016f6940d541c462b87018e3d3153e6ddc7e731e6611f7f16ac2bc61599c3b1546485869168a0cebbbbc02dcda92d68e631645a58b252a41d8e2cc651e5864afd40bb8f287e06198bec9e2beb21fdded0bac476f0fefc4de121f3010edae}
\pessHexLine{d743ea589850be352cbb353215a9d7f8f469d2b7fc6a01eb1c63f896681b6757f8f3671a671e778095498b712dd735b4eee537524b478bd291953748026f5a893ea7b1ce0f4f2bf66c6f6d41399ce27487f0062a11dcd8c9301f3cf3d3a311094f1a15f88a90a5660f538564a0d12fb1531c4c995c585b92199a8af30e6667c1b2231d894bfe3ffa91f5f1dc392e6bba6fa50718c0318eb6343897c2312656d3}
\pessHexLine{a93a46bb2b4518d7c7f624773b2049712597159425bae0e477846b12393815d65fa184ecf78db8e22db55a8bb370150dee8b9d5ec0106e91ae41f6778725b3e60cb5bea257974c3964104293298e1aa1754221520885c9496542c737310e3ec28120cab5c69516f1c4b4965f57cb5529d6d60f69fdee7637d14ac5d4202ef9c3fd9d6e234ef0a8875e71adc8e7a4db6adb04ceedfdd0c2e6c9b2f63f595f2c36}
\pessHexLine{186b1133bd76752b6bc5deb76737ec7985669d96a876d52f5d586a3644ed6e735bbbab11f5a21c836ec96f4eab3b8f2e7276ce1cf32ee0110ccf50bf8fddb79a0373f2b6e496743277609248d06055de0438c8e0573eb22966cdb253a3c3616f6abf911dd0beb25b38a11b8336b2316cda75cf8614e083cf7bc3338953d259c3c9d93077833850ead73fc0eae6fada053d801526fb916ddef245b6dafc83e107}
\pessHexLine{cbad3c95c4f1619270b6c8dde00158d0095a079ecb9e82bf6a5460e9a55d84653c8d52ac362daa7143ef7543af2acb0dc5db8bb379efb42bf41ee9dd5db875c4abdac5c98a7eeffb8f827f00504b030414000000080000002100bbe8e815d9070000a619000024000000416e616c797369732f436f6e6372657465416c6c6f6361746f7244656e73652e6c65616ecd594b8fdcb811beeb57544e91667ae4d9d9}
\pessHexLine{20875938c0ac1f70002730660ce4604c04b6c46e11964885a4a6dd6bec2d0836b75c72de4b0ec9df9a5f922a9252532db5e1046bc063d8d322a97a7cf5d5836dd1764a5bb891acd91b61f2674a969a5b7ed334aa6456e944f813af84c12751b226ffbdb47ccbf5732e0d7fc9847ef18197bd154a26c9938b5fc12def0d075b7350ba1292e93d30cd2503f5c0b55baf4449c769c772dde299c680e10d2f2daf60}
\pessHexLine{8de765c24adbb3062a52027cd000b533639fc31bae2f8697c1881fb80121cba6af06d5624b5b49cbcc7be8d8be51ac5ac15ad91a5855696e0c58d6e15b4c56603593467069c1a0af4f4ad576cc99085255dce470f12491ace5069739bc7971773707cac191a88e4b78b55f6b518db0c049c0263bb7fdf88c1f6fb951bd2eb9f122c3c69b9a19fe07de2204c3d22bceaa4648fe7d5f6db91d56ff84d8df38d4e7}
\pessHexLine{117502dfa8662f552b10a244e21174b9b76cdd700c84733d31dc16aa7366b6ecc32d2f9ff30ed1bbbac49f78937fe89444ec04a3c7dcd6086ead9a0abeb9bcfacd91143456db3567d6e0aefb4998b55aac7bcbe11d19d880d09a577d29d0967bd8f44d738746b32d3f580c66b6e27812f9047ee535dbabdebec4602aed57ee1a654d5860ba0d9f3acd3bad106d23e4f6196f908f25c3600bbb87b503f67b610d}
\pessHexLine{f1fb02de22bd5ace4c8f660262a9598001a96940c9660fbb1a11261a06166f30e8176b61518fda6ad6261b2185a903fb6afcc7b8e365ad0cbe69ba46d815346ccd9b40504755abdca981f68e9615df901f065209d7f0f8d77f6690ee0c7e7c8de684e71a1fd39324cc35124fc2ce64b94ff27d36bc9edee8d66fc1f553c434d59c9535afde6a41294b3b506779cb3a0c147a0c4f7f3742f39c59e64fd8dc7243}
\pessHexLine{996df390be1ec867aac78c63108462165224375ab5d3eae168f9c494087459434572b75c12eeae5a24b66698b8989e5ec22a14028c24f4d2f42585157984f12f299b416d0083392d0331963efe1f039e3fc2c7099e3f428a677021c286d611a198732408ce41abdd5bde76861e13b4942bcd5b7a28d6e87df53f6841f8310075836b3b93375c6e31191ffffe2f4aabd7481a49815efb5dd3b739d5c4a3fd6b27}
\pessHexLine{63f49014d081749e2a124dfff6ec901f323bbbfaf32111701fbd45e801c9fbc091a9cee50181c23f0717490d9a5daf87d34324f1b8575d204a851d60ca72578e21fd23b379db3745c30bff6b63e1db91c8718dcc0f808eda3242cc60f7623e27df0d7eaf800463f449aa7f20f1cc1855de434f15603c81aaf1d7e05f303c493a2d1e907d30c4136b45947f1ee6859242a8fe5f605394c67a74843daae12e13ae}
\pessHexLine{e11b77f0eacc2f05696914fff01e60b1c24de725e507b9a9364583098fcdb7971baadeb190efa0534658f180fab369d089b44b2e9125b382eb4cc71a5f3a230acfbe93f666674b825102d91d488166a3699e1bc5884524be88bc86c1b763c3c2ae47250de27dfc9ddc62c2c945d5e908262e92f1034cae385f47bd26c2e6d0b072fe80b54f46c6ea1dbceb70bfa09d7b9fb95d87445e362189dc8bf1f45c1ca3}
\pessHexLine{3758851d7b40123f12013ab5c3f047accbe0caf101cba6a87876e09b65386e10df96287e7e8a0cb39ebdec72381679ad5abe6583f69dd2ef51f3245d3c8d7e7b760469365740e5205403daf305c07d521b84e23e3962c1bcfa50344f15281c396b47850368236aa5e29b8d2869c63427903b511ccea7a5819c0d745d9c8de64e07522c9e5e440589bf80fcc1e453f6531896364eb58e69791ec0443ac655f838}
\pessHexLine{04e992868cf89c4c4277a8de212e91fd433afb968ad122e23dfeed1f715f18caedfd7751b15c08761cd8ec30208eb799e8aeb3d134a36cdcecb156541ae47e0a183d6dc407378cc4b3825638139d1e153e3602a55d7fa9b9c14b88f2dea93b15ed2c1c389fcd19930e46d3e451971d35a48bed7cc83a6ab63282dac36a6a7f9bd378bde4d89e51cc3849fa00368417ce7e4bb74f3f43d259a31abaa6fa9914c7}
\pessHexLine{c217f81bfcc5c42b1206371b1c7269f8e41b8c919b26c39ca9f438496afe979ed395e08b4ce677161b5d7eeb75f8e64e90ba6e733c97138838994f5ec987294cba97c64865f3e90619c92bcfc168c881cbf39355606156a114a378ffc0b51a2accbcdf0e5955cca24d88e25db2ef9c171343fc8a53951a8b174c7c21ef7a53431a994e3c27300a82e2323b0ce34e6ae1381d4b4d236d28cfed3f5d2e7c838f25}
\pessHexLine{dee4b6fc1430cb2f27f130368003c53c0ade4c6cecef3f65a6dbff3c3331bfe112d2656bb3d3e652d13e65de4e0bbceb7dcac070e269c491f3cfb13665fefb0b27e4ea14c24560da703818743fb777c8ce02ebf12f9aa1bfc03d2dd503abe3041f2edfb8a7e1f1a79f0e0526e47bb8782c10f75c1fd42c0e6d9f31789ceae26a4d551b1e7ffe379e5e152bbd691e7ffe0f6d138a79cbdb02eb508e2346b03f84}
\pessHexLine{e89076f7931c881ab76ff84bcd801284eaffcd400afa922494652035872f1586ef0877b568dc1463b87ea05e3bf99a70b90d537b711945e20373718bbec6a4af62a815f4f2d72674066a3051f5273dfc6ba3565c2d93195750e54b72c510d98ec8e58aa71e71c5229a4e72c89ff3f1399c3baae351d90d001d57b4af03a561e4f1318c5d0b25f64b6492bfdef9bc37a5eab073395dc5f8e734e2d924abe8b569}
\pessHexLine{561df7d7791c66a5fbeb8fc4e7f692f3743e170d334f469a27534ad0b59a4662682431cc873577857a374467b53c6aade0652fddec99d3d7ed0596096c4c5c56f4f793ffabf05f504b030414000000080000002100cc34484691110000875800002a000000416e616c797369732f436f6e6372657465416c6c6f6361746f7244656e736546696e6973682e6c65616eed5c5b8fdbc6157ed7af983e958c69baeb}
\pessHexLine{f469938d61cb3652d44e365e0306626c054a1cade8a548654849ab7503f42108dcb7a24091c7bc0468fa0bfadefc93fd253d97197278d36dd7491cb84512899acb99733f673e6e349da52a17f793205e6551e6f7d364a4642eefc7713a0af254f553a5e4288fd2e4990cc25eb469fcb18aa6815a3d95d354ad360f7f1ecce4090cd962a48aa419f56994c1936814c4fe9f925c9e49f56c0ef465e95c8d64f65c}
\pessHexLine{0523d9ebddb9fd3bf150269914b954d30816fe7d2646e97416c3b222084325b34c64a32011cb289f883481a74a26c1ed61303a97218c3547efe5c13096be783e91225521aca55662c62715614463f0639084c566623491a3f30c9714d904fe1dfae2f69d5e124c65360302c5f1a39393e63189e2c7511265935e3a9389d0077c01fbde47ea44634af3c9c3e307f3280e450b7378d17e3a4ff228397b948c5238}
\pessHexLine{ce59f1e0617416e599b0a41e24e7d6d7fba31172ed385aa4397fae50f929e8481c25f2493486556a0fb56a886390b97a10a97c12062b019445e15c3e0ea651bcea65321fa433dc494c830b98a9f2a10c60ad830fff00ffebf512382bc8704e121199964f6f11a8889ebc5e6622cdc4a178023a22aebef9d7d7c2e9c3d7e34001e7413899a011ae787d0e8f79c084f46905dffbfe380ef2e33848fc4ff5c373b7}
\pessHexLine{d703592f02d49ae150c9056c9b23b3329a70527c39127a21ffc03fa8cf41759138c62966f7cd781727f88b20ae4f0a69d53afbfd90a5c4477578e572b192dc508e8d9a3e4b61f4cbcfe49752a5c299a6e13c9ec383d3e674f7148e755f29908d038ad81c207efa4ec0722e90d61302ac495c2295cd63e95f67f86b6d11fdd328e01f519dfaf07999f9b14ccec01afb7e08ff2ccd12388078e1acf7383e8d7c10}
\pessHexLine{25c49d19301656a0c3f8e9f87122c6f34444e2e813e15c02c7ef8ac8c3f3c919d8271c09e75cfa775112c291c97c2a15b2d1d1db9b39ae8b84bbb0b86b695e83b9cbac95b95b0aa12a45f07667e455b6e0798bd5fb43f2071d0a539c59335dd0394b02f2894c959c1a551ac8af40436cbd2a961220a082544bbd158e027a87485f065e1cbc6dbc122fad453c33cfeba4dfdb56f640618d7f5fcd2550f73a3126}
\pessHexLine{ff3acbf1a7c3a6eff44fe897e46ba05430af02720ddb9884cb9390da1ca63ca0fff256455c7086e9c5492e672088d0f601a0554e00937083beafe3d3497429c1d0c4e7ec139f06d9f9b666b7a83a2492b031a794fd8a3f4a399ce5c0e26c359d8aa0579ef9250c338ee9f49e3f8c20baa1fd8030c182f8a41bf2055fc1bf04b183c6c30c270fd419d0806a03eae6380b92c90fee6d58973773f513f8cf974fd3}
\pessHexLine{708345b97a65566e5ce42e9dccd091093e07ab78a9eacfe9b9610bd176698efb811ee68a055ab93f05df04cee04cd6ac320ebf20c5fa75080e473cc6df9b2688627d4c66b88d54516a2f2027eaa7595ee12bac5132b65d76461c9d6afe7308c7782c32fb41c18e3dec7f5f533ea4e9ec764af7e8b47a4d972d049c67a150e514e3354146f22227395b0e9436f0cc34aff4d0a7306e9426674a60040c6633184d}
\pessHexLine{dfefab33e1a0c0c714063bddf54ba74dcbdc52755cad3b6e491ccc832ff22218e5621bcf308085e6529f7ed0f67f4ce36f4355202013a413c47194a1ee255202cb93d4cad285ced23f07e9ab6504893f1c38cbd51ca881e4be07e609bf708e4fa9ba927318140153472a85ac7698621930cca45a40fa6f2a841cd2d58c727734f931a5e6962639cb491a4b2be10437be51b9749c50693a856134dc8fa385bcd5}
\pessHexLine{c23548cc216bf547328eeb7a26aefefe03a622c128ca57c5aacb2884731c8a61943fe164aa3aebd601cd5b826c1f601a99587ecad1c197ca1088c0fe7110294147d4999995f615b1f1a83d1bd0c3c670849072373dcacf5364960fbc0c4fd2a9bcc70ac91e883d8d4ff276d9b89d18ca8947a40090b89bcd9130589456e761b8483024b5267f005ffc03aff878d7758bb43309a310d51a579806f968c2eb6121}
\pessHexLine{484cfcabc8803071b1a2d5f467efc0d53f26582c6a6fc94b6a3f712438d3dad651e815d0d1acc8ae036dd81b14012cdc336b0e5830a7629e6129874ad5bd6ec724d21933ab209b55db0925548932c45a1d0e50f769460b88036e11b8eee26a0eb9058bddce1817ee6369ccab6316cd46fe7c52abbfa934071ecc158409b4dc0c2a3888bb76490fbf67f318ed1b47f468c45406d95c95160cdba2b56732063f01}
\pessHexLine{8fc94db0459b38c1568d89ed6fcdb069a6765aa5ccf8687c1aa29597a6ec9ddb1bdc82d003ed42b5084864482948961c079ab7c34eba2da4b419323de3936d6fb950fb47b10cf7b4b4b76165bb5ad83c1943bcd63281ef6a59d441266e4f82040ecec6e3b07b2a39bda38f6a2d07ab165e3a8bf596de5dda19b1d8e65f24826d262f8e98771b8eb8e190bb1db37ebc66b2d5467ec701e0d749b090427e35c7aa}
\pessHexLine{5cecceabf5e99ea8e894a51f5a9d6a996db980595e6b16d107c5b06e2819f3ee572260952f560f8c7fb0db5a766162b1ab997a9bb30df41a876da73d125b6fd69608ef5e4b95d635406fd7379b5ec2c8c02e25987b57dffec344130c0e7d1e775acdc18becdb0c3dd5b3b30964349bba314559d3de85116dd59c182bf0d96a1c93b70832d2e67df378f1f1479fe05abd5e3a855cf886db58224a1aaa51e403da}
\pessHexLine{450ae702d4034b6408b113fc7c21aedebc695356cb5439b45d9886e151d93cbc95166d44a334e9300f20ffbffafec7c01b789328bffafe3ff823e5a153391d8c217991ea6930f341ae938bca9495375979c0213d875365d415d08901baa441341ed3bc28af4c8c975e9cea5946d56002a6c35cdf4c8a7ed84b523b8f66d47a5798071d734a7433d9c9ab344a308402c76e01af8ed8a94174d63cabe4fb94524c}
\pessHexLine{830bc83830a1708698599821d97cea67d1a5ac0eba991ce8d61f3f20874d2d58edc0d76a04ea34d3ac5d772d89ba6665442d9c9fbed37a6a148b824059833ebbd9c48fd2aacf821cce35806c7600363ec985efbb7eae8224a32ce4d796195599b15f8ed42cd23664261d7d9596bcc4c8ec3c4997684dd636476b3d4e2d34eb9394d3bd6a48f66a01d06bae7d4a8ba1eb357a84d72105d1bea545754b28b745ad}
\pessHexLine{cf53bee24053fce0c35b3d2b9bdb6a4e8bd6e99362182be8414a3c7699386ba097f098979ea849d513103e37ebd16923db69ec60f48302eafe0ea5832fdb7a15e0ecbe5391c17a778bcd14c5c13220829c054607d0f9a083bd7af33711e9aef2f692f4f42e0dcee025bb0fe6f198fcda762bbe8c4e2d55e01e62fbc266b570c02e36692c8b3e37a375a22487b4e182832c6b18e9cfa90872fb61234b282d1127}
\pessHexLine{7ba05ca428fceb00c89349e8716c639de246641112f8ab43f7f2f7c357c1482679cb0d061d28837fc990626bd51c7b1b2d4b4b50df103613e3329cdf5cbfe17d44dfb525622555ed6d11cd52cd32e291dd2931be649bb273d319db6e464bfabc4d1a8ab17843ec216ad7914a250bd600a6135774cbacfefa480b1739b412a800229c2b74ccd89d9be9ae1db5d77a489edfd6b8cfcea319b7f3ea9d7beed221be}
\pessHexLine{070c3352325ed5baeeef93e05f3c09dee57aa0ecfb77a467efda3d80fe58ebaf5dcf9350016fa8e01b35a25f37bceaad2778ceb0936ae7fa7d3cf9a5e349c543ed15517efedefb96964269699ca6e7f3d98d74f1ea9d41bb67477b1510cbc36d785284e28dbde48ddde45dfbc9eb95ada3f35d66d45bf6f97f054df08e1ebe1814d93aeb875dd156ee39d8301ab71d4551ec210f180e60df80b4f1a4d527df98}
\pessHexLine{3fd6a886813e1cb571ed84bdecb89654950d54c6d6b6209737c1215a12afb08e5dc6b808fc920a621dacb2e42caa30f83818cab8042a0c83e49ce2ad0e00086fb4eee03b42317a85639542b193843b3684a3a4084a66ef41112f9c821c6bcfa273dbf79978b60ddd1035333c8be2d35e738f6c2647e8b11b1b983ba6ddf190ad10dd4a73ded8453b96f72eb7dedb98cae951158943d7429cf1b4ce710ba9f125}
\pessHexLine{4409f4bdb6800814dbce3c6ef4d0008761b306e2a68565d06255fc6c37ef0ccfeac05a83d66d9143177f0983eb74c3865d02e756ebaa5685da0552ea719b8505449cf38ca8f8dbe3794206ed63cb00a2dbb8bc777b007b9fc81c22a8a31334a20e9b3c20f5ab376f9a12c0a2cdc10173ba0cc1f28a72e20244e3c12f1f8bbb7fb19391ab37ff6e9d94497457e8689b93aab70da3603491a17e0fc029c2fed537}
\pessHexLine{3f88ab6fff69e31941025f98b3144840e15c64959cb30281a472e1a7eff0971a1ad2992748ac461c1a715e647cd58ac3346e14c62e6e83624467e0c4ff2c578cd93e8071b71c4836f109ddaadda53c99a72a891ce5deb839122fe7da29374557254bd4d8a5b8d0ab386689c678506c0afd1656f20bb1e089de1fdc5ecbed57c9600d80dbc4668ca3878cb97794782e14be946178cf4648c817ee1a2e3c93ad2d}
\pessHexLine{4471de07846d8b43a33ef4b9d00a51ac4a90ca75e2e4edaa5ab2cc0e8f9619120a1ff0dd0abd3f3122e3548140a50fed1717f054d669ccd0966688bd9b57ae83f778c8762b79f0900f6dd86f34c07df09fb47581feee13212c883d91a1bcec4de285378382d7208ac997e3cf7cdbacc1c13d73f25dd0c21a03b706e14d9bed8ff0ee060e6fd0c712ca0174b30c9958df40a096edd863b70376bc15ee1855ae5a}
\pessHexLine{926f8f3aa66850af8ef1e90b6a2eb7a553cd6296816ea8a245f429e37bd2faae8209e6642e4c6deb5e0581bc07daedf6a868c24be206041cdd67bf125c4d13cb53e138506383a7de0d7fdd8130b936a9d77a45ea15bff5d485e16837e35726f061d26fa5fe5bbde854bc3dc5ab6e4eb4f466c56dd59a5c1f739eef7f7c851b7bf53be16ad160eefc5ef951f604e11aa63b10e4baaca1552099e92a69a8ed6457}
\pessHexLine{1476def7eab45cafaf7dbc599095c89a5fbff4c5019ea50e5ef34e3494d94845437379e5d54f675d50f1090d39e039495eed6c3c233e1fb16037144b3be5b691074b7a24706fe65d5afc812d9fb0767571fa2531ee94920d5a40f1db81ed9cdf85aa2e9acea59c313d7b7a2b72a8e431ad38c00fab97dffc33fe608bac059261480392e80502d4d067129140192bd44125e4b021e039bce231d066ebf99992d8}
\pessHexLine{a12952b1431dc6da63182bad11851dcd3a9c070f5814fd33514915ad4aa35a40ecb074b5dba5f174acdf363339760f78f341308640a285699f6f1bc15acc8f34c26a61759336068cc0d56d9ffa1b3664e4f4a982edd33cdf88b03be23655554474fbcf2525f0e4512ca7f7104fa63f1bb7c45777b45b97f56dbbbd6d9cb8b9a9c7d7d1807b19b09153742d6839e317dc1a1c52c3e3305524709cb7cd9b409e49}
\pessHexLine{22cb1e60368ba37c108d33fd7afe393cfbdf7fed9daa3d431dac39ce620fad0ead72a8cf52cb49287ab5bf98584b986f2489451275039642327fa6da71b8e695b94e117346aa0fd1fd9697ded2bcb155a6ae4c954e782eb2865556cad44123515e6bff03e3c206bc32088fbaa4756c231ad76fe26a777d7ebe275a69ff3baef69748361405fb5c81197e549acd2ef72474aec62d4ed1e6c339acbd4ee77927d8}
\pessHexLine{f2ce1d813f1fdd0cdce2eb2a787353ad45a4af05c89973da416d1d6ad3d904e92c6edd60ef17280e0308e35e2152e4edd51b34be6ec70e61c75b09c5b975aa5e2978baab266268c1f5e288e6cc594c7fea41274d9c931ded50061f1e9535f4609ca6393025c9d7ef4da037960de4ac15999a1e62ed053f9dd2ed80aea555f16c75e0acb71d4cf2a32d344bbd5dc4ed9adce98611b6ac09dcd37c0b75beb603bd}
\pessHexLine{19e9f57c9851bd9c158f98dd95564e95003bf32cffc681ce36f7665fe55a1559b001dcd58122aed735bf2884b8aca23cb6ef968a9941c4fbd9066df41e46fbb3c068951cc36f58bdee0ca5b57472571cad776fc0b5319e691b442433c3c01adb40b865def9ee03a7dea79efba79e4ead08d90d35a20fc5a4d35e666f97aaa09b460af7de26c13395cea4ca570c47f99cff600694e6d46d32c47af8523ebee186}
\pessHexLine{4be6086ea15c0fd1bb2d60e15e3e51e9fc6cd2c40813d6d70347467f7aaf007dd1df00a8217fdf9788bf053bbdf65f19590f5eeafc7323ef36bef8e6acbd6cf41ace54514610295d7d357c0398e4f7e1f5dd37db0ab8f96622ce4e3867860343018b09deb5a0e237cd737dbd656a0e7db95147e36fcda7e28cc4a45a47bdce7ecfdec66bc0530d66b56a80d7741bce0ec05197ff34410f0a09fc678bbf74fb7f}
\pessHexLine{504b03041400000008000000210042f8ef5fec0a00000828000027000000416e616c797369732f436f6e6372657465416c6c6f6361746f72456e64706f696e742e6c65616ebd5a5d6f1cb7157ddf5fc1beed4aabb5b48883d6b01e64c74102d8896b3b2850c31e7067b83b03cfd70e395aad0c01055a04ee5b51a08f415e02b4fd5bfa253d979c0fced7ee4a4e6a23f168485e5ede7beee12147419426996217}
\pessHexLine{310fb73290b3a749ec6642898b304c5cae92ecfb2c5805681d8d1e9cfc8e3dc9bd95502c8905e39988390be240053c0caeb90a9298f1d863ca47a3ab721e32c92371e2071276b6cc0b5ceac3b3ed6893641f64ca5d7454ba7f52cc027b69aed03512b144673963270f4631cc98ee2f9fbd7eddf5f1d9957073b23d4a5211b36f63255622fb46702f0c6251f85cbcfd53927917daf5e2c5d73cc89e2608830cf4}
\pessHexLine{12bec2cce249503c5c842bf8a6fce839df18ebdf6c1759e0555396665eab2cc7a233614d24d5532ec5ab3c662f122f0f39bdfbd074e7a58f1e2f448400f53affc6cf84f493d02b1b60ed9590499eb942b2973c1559619bbd4cc26d9c4401e52a4688b0a65cf1452898146e1d9da721973270d14b0ae524a95e44c4af3063a616822bc9cee6a7f8d36a7f25dcaf44aa7cf6c543b471a5b260912bc1de521290b8}
\pessHexLine{2c135eee0698ef1d5be661f81a89e12b517b6507fc050fe2994296ade63a46266eadf61163692696c19535c4e54045a0b6d492660942228378f55484a1eccc9635d2504c819704ec13f686406bf0243c768980255985e60ae4686acc5478c40477fd51265c115c0a5d1c00594048671b8047306489b9f04aa3d9134b6444e5e9f7a964e3983d62b77ffbd7843d3a67e30eb2350667baf76b05d7583c99699372}
\pessHexLine{344ab3e0925ec1c3241311c340ac53780e326e99ed8b4dcc6efffe4b1dbd98265f6c11e16cc3dedefef88f5d7e382116f90e7dc515aafc409f690cfc7252c13fcc54c66379e0401a40034b5f47a372b965089d4592234ff68aabe89a75ce8f7a56eafa3c5e215065d269b2f9f160ac6c1b459cca918e490885c4e7c87f99079acace098d4b22b1e235e26c60193e2d215701c8a3a058dcc96aee543e572397c7}
\pessHexLine{cc4dc4154876a66d86284dc02d97e0078b8a2bafb26423a70cd50b8f124fe059620718113cf11c71f9416a2fb8e7817a60031c2359b2d4208719fc1f5630454484ad115da644fbead40ed639196f241e9fc3c9e2e75050db46cef0b002a9508c4132cff13a46f32250d2b4cb3c9a4904a8d903a1646ceca3cbb8a8730d1e2af68a9975c5c7b031997d63b62060430fbcfdf417843bc2bf9fd8000ad12cf560e6}
\pessHexLine{4ff5186697cb311bf721e578d898e98187c930248358658976cca9b0942411b50f1b7674171a4421d5711b7fc715e2ea809bc27e47279343b158e1304c36270b142e305027d802df6809c26ce0cd0025e40b11da841a092eb14d028842065e2e1a082a1b074194b470b42e1bdf7e27fe2c10bef53b838da541d09a3d66f3f718797c9c0008066d15fe5aef756a4a70c9340c5403a3e70c90a731c50b8cac0dce}
\pessHexLine{8f167a637f42f39a009391082c4113691fbae326efe7e4e0c32f8fe6efe323f46a18793f87610ad5230dd92be0d5383c65578fd765115073c6bd2097b5af58c8c672ee4911a56ed9bc2802deac1c249b7e6026e06b86399ef456d1757f0d9556c9d02b2819d9b0f4792555d95e669085a65b69fd7a6f755d1f505bcd194c819919c60664b394669b308d314292c18a4936e5ebda04face75f86d5583ba94a867}
\pessHexLine{582a6d78896d2157281ad1d6cc3a950c7c57098ce2dd4525693e166574832d0f4f5f07c48db73ffeb3a8233fc54b952898e3c7678f81465224f06e5c5ae7cc4fb11f63150255fcf61dfbe8964a92b65a04b2de766fcc72cad94b95cfa34520624bdeb3157401586bab9b235267b9acd61019b5d6bb869ebaef2eec9772616b7b418559c0e50e4b1a97be8f8de47b6e28613d99dc74951859d40cc63e5e60f637}
\pessHexLine{db54dcb0b7f04ce1895dc0d367785d1f212ee027f448063dd2a9d3673bfd33a36e3ab5393e745c2ea1d1990f5549ee960dc718de6c69cba6f19049f8fc038d9ccc108df8076817cb56358d536828dd55bf748aee44dfd932ec06d5d8f7ee18d78f60022855484e1dda9f6e4c78aada41f7993e95691189ceed5480c30903940aebfd4f8668b4e12ae60786bc9e6e8cf98e4b1b0d9af28bf854489a322213974b}
\pessHexLine{e5409859f21b3f913ec63f06acd6da28de5a6b3b626d3ae24c0871c19c492da38bf276c02c74f2be0f4d98d57718c7545761f7bcda711a07b2461ffb10d2b636add35a46b970795a2d41988a664b1e128e6a51610abe6789f76311b3de0e3bad3b2bee3b6eb6bbd98b6e9bdcb5e8725158746bd9c4bc4f0d5435e97a9ebed8a094e98dc41c574a4e2ee95d9795b84a717a8d55439395e13585f76be3a3aa8642}
\pessHexLine{128cc7a486c6e3dd970533718929e24734eb232ac7e38767738ceabd78e8749e1c159331d286e3f9efcff4eba3f8c1d9e9e9e9a42e46ad13aafab78e951607ec9fb8009999a36f42b331158241d7782866519ad5531687dcb8ac689c90b6c51ad25cfa0e0d2a7e2e7821ca43e205fa27593a7112c7628517cbbe13fbac4c712d9be80cb665e652ec126f1a5482960cd244ab97fe62ed2dc92961913caae9ab41}
\pessHexLine{ea4ec51175c510e455e210a91abcccf1f70c5d7564ead38ba1f8c25c13e81f84489b82a95400bd702f0bab0df7cfe08a5028a6a566533bece1116b9fc09f3db763066a915510051c089ce3b3d3f917479ddbb35ecc4e3a962647e3b57e0072ffa01f1ecc1f5a4532bcba81f2a9b4546426a032fad5bced75f6e002b35cfb8d4aad8457556aebd6a9624fe555cc258328c5a120dc62df98da17c1333b0fefaafe}
\pessHexLine{55c5da033b1bcec0b67240e976006a95eebabf78db12af4a869b5c8a4cd631b22ff7aca31dd1af4dca4d8ddaea78c04ddff0c59e5972719ea350804a7cc566b3ee22100f4f3a290fbc3ba8fff8aec2df3a6b75c47f7be17731d5affa1b52d4129f83098babe2e989d964c795bb3e522f44986ceccba492d7b5530899c06cdb8acf47a58611554c8b6f4eb411b961eed1553d8f591045c20b28598267c07f2664}
\pessHexLine{1e0e8a9d2a8b77963c561607544f9db16eb60686b43383492c279bc774d8f2eb20d35738a67b49c39fcc901d7d5692ac756f278315dd12975ba4096420e4d01ed913a5fbec9456c80637c4bea00d9fcb8b680e5adb13cfd62dc1ae897c4b7313d27434cd0dea7209584bc3b6f537214c68eeea63aee88bd13a5f048a2e47476ee20b8c5427dc256a62ab9ca38c94808cd11f01016d5566b4cc787f8a4a20af73}
\pessHexLine{8ccfa3fb0b77bae63b00cad34abfefc32f808645eb2b4e4a5121f9fe68fc7c95c73304a3aba16f3ffdbbdacaf6cfa1bf7b9a9bc77376bafb6439707cb48fe2c58e12f12b181bef38c90e2dd2a9fc3f3d3e687cbd80f3d3e69e7d8d8a72e0c9543f342f030e93cfb407dbf4d0ac7883dce2ae2314907092e9eb6883554d1d92e5b18909417244d79e150a6dced5aa3ba60f51e67311650ae28623c64188672fe3}
\pessHexLine{9b5e62e941ed67e8ef0ac2fba8a506f17eda6865b8237f7451b771dc268f16acf7cfba03d81d31377845b003da3baf2c0e43f76126ee07f04345e6bc0478110dd2046e1217bfb360006d4c9a0ff42e50ad4a764d79a602d7dafeb6a38d9fc8fa007912c49eb82ae4030b247d5ccd3314512f0397bffff29b33303afe9559379b3b78a68df701cb4be8b059b14c7ff71d9eddb5f2a146f781b2c656a307106539}
\pessHexLine{518f5cbd0fcd1b44dcfefc1f7f9a2dc3697d8defe0af7ffbf37f2dd214217676f3fb2028e8297d99719348986fe7086e9a12017ac20df4ef316196e2930e91eda8be8128156b2e45bdb597905908a833613ec72fe9ab7e2d2d0c41f792670fe0fe2fe4d9c1df4e26684370d07c07843bcdeec5e18182f0bc3e68efff067418ebed40ebfdb8fb00bc8218e9bfbdbf38f73f504b03041400000008000000210001}
\pessHexLine{debe0c650d00009838000028000000416e616c797369732f436f6e6372657465416c6c6f6361746f72457865637574696f6e2e6c65616eed5bcd6edcc811becf53746ea44573a3411204f22a80a45d637761ef0ab28005628c89d6b02932e6b0a96ed233a34d801c82c0c9299720c705821c9227c83d79133d49aaaabbf9371c4923af93ecc20664cd90dd55d5d55ffd75b5b2452955c58e0a9eaf75a6c31359}
\pessHexLine{cc95a8c4519ecb39afa4fa44145a4cb27b0d7b9a15994eef1e7c262a9e1522be7be473c175ad761979c28b388b79d5c8fc59a6e17536e779f87951894ba19ef24c3d070126938f1eff881de5955005afb2378249156705576b1667f32a93f4318349aa045e1c9f68260b56a58269be102c014a8f2fb26a024cd9c248b01045c552c35468c6350d872f97403a675ae66f840ad9e38f260590d0259f0b76fae98b}
\pessHexLine{179b4bfa7425e635329dc85214cc4aff350879a444c1dd83cf048f7350e7711d5f8aca3d3d4db916cfc542c212eca3b3ba38135ad66a2eb4217922eba2ca8acb4f8bb984955fc203a5042dfd680ea334a37d3dce0a76ca4ba18e3355a5315fb30d59cf61b13d316922701c4a69f064b8e75c6bdc984901e4e4a2ac2b7e91836a8d04132daa4896f8912df80a08a8ea42f04ab3fd1fd3bfc1803331ff449455ca}
\pessHexLine{7e8eef26a5cade000c50fb12768529b98c64212260e0a5ec80ddfceecf3ef3e0a9862fcf60bfd8995c9a27f0c07c5ec0bc039cc96edebec5dfda67071306ff707b458c7ba1598a6ff6a6ece60f7f3304c3052f9997c0e257ecf01783b1abbda9ef87ba06ca87ec620dd4b222ae69c5c4812db32a85a7bf664596d3740032e315e06b418fe788c2245320319851ceb2144691506a0e7bae6931218c8e70640893}
\pessHexLine{71194895a924070259710ef368c6bffe49e4dd67b1e2f38a7940d18cf1c34a71e0e67dc9ab3017118f63d05f52b130f45b0dc722811fd8d673a11604f26f0aa3e0dfb06f96a9048dc3b264a3677ae1e90ae71e6c42297c416f0a9fa4f29475163094a684395a2aea1a8cb25412610ad03d1179ae6112f37e253364bfd47b7b521f127f4b2a17f4029fc06a8a4bd008d201ec3c833738176c593743608f429d5d}
\pessHexLine{8bfe20430ad569d974494d1f5d90151e231d2418b748e3f8393e84df59addb7996604a6f8146fb8279f2353c44e770aaa44cc24f1aaf145ef09c1773119f0b502868373e041b72eb44b57a4eaf9d490bfeda6d45cc80a17ced8749ceab53a0151a3fb906911587318551820f52808b7a4dfa3f96327706f095b13b6f60eee129b8c49e8a7df6efbfa00a1ab8ebfa0265265cc4f03d07a775826f6f97d8db509c}
\pessHexLine{5982a5708d500a5f880afd99467222dc0ff7eddb121f5ce383f00dcfcdc3cf61c697e2974249307419d7391167a54fb284f6d19702e76d9ff172d6cc108bb25a77c733aed07f1cc1ffa02903481a7bf3eddf973a903a00830c0c9482340ee4eb40dc7cfb0f989c72c0f89c975db5f4636d08b42340c5829820b209bbce5a1a1a6416235646ae5f281d9a115e0cf1a9d256d7b02244f376cec6da6879765719e3}
\pessHexLine{6599af5bdc6de104fe23caf95ad6158bac7ba1d97591c83cbe9325f99967349fa6c5e41d65019c5fc2a0a00cae839319bd920b71c99d1e4853202b7932e3c65a6f6654d07a17e7f66003dcfc651683898fed46b3bc584010152a3243bdf2e010d45838f45eacc9d3722b2bf96883e30814278a78c66af463b895be85cf05b8f39394ab4b819cdb9ce4ab5283c55c13c2a7f0ff34dca7ffa77b9ecb604c2ad682}
\pessHexLine{ee84c1aaa6186c1266ed190263418a4256260e6e039ba1064ea7787d8603815a3313623681a0ce60fb2c7cc004a6686863467b122ec912a7448194ab53482e00a448df84491267441a9739c20665c220c2f1372064ac0308a412dc6b45912ec53c68f807f7601c9830cbcb087e669639d873bb2c48692e4ce4ba6d2584e82841e3f3107c07871d206e356ecbc26ce51981bb03e0bdbe26f776b5fe3dbb1cc67e}
\pessHexLine{f2c8435c2b8cc80d98bc5b75ea20d864e28417c879f6bb91126c8bcfb36a0d16d2dd3db5642f090e4ea3a3061ec0a6073b0a31c31caad9929b3ffed532706ea26be8a31eb34bfe18f40bb1a62e7169832540c100010293464850345403f6b9f543cb1374ebbda4b0cd2128d5dcae1d4b04223d3eee64b43d0a7a84b99d59c90aacf2e0ce34b5a5d7a6ab870dfece294d6fc70c4df01dcdb0c766d4ccbaa6e650}
\pessHexLine{434ba34d069df4573d27b4630673db0a768f78e6df0323d71df0ee2eb585e8f09b719ff5e26b139e7045a3592b08ddcca71088233006d2480c4ea8425235cc7711e9892d083ad93f94b129a5ff2e46a263ead8eefdb659264f0bdaaa3e48e505ee0e6647196646900aa1b29b7206676139d39f6444445bb0a60bf877e12772f6e654346967dceec412fa85667e6aa225da79e3004ded82d554e39b3b9ed8c981}
\pessHexLine{bf823686635417b9163bf01fe5dab0e8d1dea8777b155924ae3e14653ffca2ec9ea554dc544e6c50b85b88b9dda55d6b206ed51b33d41a51602e0361cebd78c30cd4408dd2cffd602387a51aed1e796c87cad4df5a499ae30f2bd1c74fcca10839d897bd6506f7303db09860270f0113662367229fbbe343e6150dec965db3f3dfa3d959e3d27758d696a8b10d66dd9a1f0f539b83cab05d2d153eed0917a644}
\pessHexLine{25d79aa10beefa7961bd7cea2aad34036e19baefaedd35b51bc42199447915e97a3e8771997e5635c754b0bb545fba232a1720716107a8f6b0422b20eabea57c48df8ca8162cdde20c2704c818698b2b433bcd666d61687dce38755843dffd20239407de77aa5fefde6b6b03f0c445b25b4dd8a3c5a06036aa47b192a51192e179e6d0bca964cbccfe6516774e33369fc301012e620608013a59ec862360347d}
\pessHexLine{709e614b606a808291e9876319039327ad0c36649031405a6d1b07f1b9ca604f7a8603c9b95855775b4e6777fa22047deab371d0e0263c183791dd812e6c20f3ba1b181f3d7eccced3b68bc2f43c15719de3c91755f6f08e53a7c31ead60ef45bc11100f95e038d6ac6252d96584444e5cd5c0196aa70cde5659825d189413ac68093472be64d8ae51b615c280975c62dc9ed01979954ac8d164d26fdbb812c2}
\pessHexLine{89480d9cc6c9639fe3fb0f620453c22143f54db9b0ddcdabbaf81a75459bebed0e7a48577bde00f4f7c3f0035d15b60e01e1713f5770abcafbae01ab2d473dd874aa68e95822f79a72ae49fac219dae0798f25dbda633d037344331ca5fd05e48c157bb100b3726c366300589c39bcee6fb91cecfa957bf9d21ebb5fcdde231412b3d757ec63367de5aaae36ef3748193c277a8ea32ec1eff4d004ce3da3a37f}
\pessHexLine{fb0066b60407758923829a434624c3e63cffd51405fce9cf1e4d5f158f60548fc8ab295635b4e89bb7bf65ab9bb76f8dc0015b7d7ce550799e01de2a53ac92d6ad4e7be9daf55d7d08b7e361a2f84298fdb4a7dd66bbc2123e0353522caacf28c8ac1085bcee1e696eebd3c076650b12ae54c6df50fc29ed38d8c952a86a6d0747b77575206e522a57e75121a26b1a04b90d9da8f8864f685f983ecc368a4dd7}
\pessHexLine{670b450858107d4649be87b64c7f230ca0cd8c2bec8bbde70ecd1877b0ef2d4d9ab2df9c412f76f3fb3fdd251206879e2a1a8cf86d4ab3736f67c32db95cc9f670be29d8953b33d9744fc65cdfc1696c31d48e9dde729c67f694c0948344c7a02f48da560307da54278ec70ae80325e4c056441dbead9c737974d5414b7b2d61d55c4a185c4bb04fe846c20a87b577115c35b7428a568c555349f8bd33713c2e}
\pessHexLine{815130994ea3d72c5d23073b6b6d735177a3016b24bcd110c130dfdfecfa34a7983838e8d672f4804e3fa1be8ac06667831e805127c2a6e3c4414145b7fc6c8f415b3fdfba6757aeeddaef23d657b652bdc2b2f11571457c35b5a291a184e00972e02f2347d7e374c959c7edb50041f7690efc533af32704ae3a0a36b2850b70b5de572acc8a1c46fa3e22d7ef3a03cf793d10047e21d093ca09a953b964855d}
\pessHexLine{43a2202c90eaaaa85a4a125b8b3c218a66c57eeb08f02d28d8346b46daaf9b87d730ca0a865ea2790d84268dcf327633711bed2e3f8ddc6102d48f262b7874fd2163f9df652c78ce76142f3250802c6e4b5a202f589ab0fb7d4908baedf7a6c38e12ba4ca7ed9777faed2377fac27e0f7e7f73fe77dd6d1f36f9da06ba5b48800be66a4d115cea834300e203bbeba6e1d739d0bb4de22692276dcef0a0ac1463}
\pessHexLine{46a520104a35a13b72f3941797e23b6cb60f1abe935e1b3c68a20d44afc562d66960a1128c48e31de7debd97f79dbc7f27eded8736b7dfb5b57d78ffc6f618e2b7e2fc3e8decb68dbdad89fdae2decfb5607ef96e30ff37cbca15106cb60ec74208c67a3ddecf67387d050c367a3b7094ecd4b73e1392cb33712e20ba504c191527c1d5612f54f3de47627e8dbd3baa03437c42bc8512c928dcef403fad2635d}
\pessHexLine{e9fdb61fed0d2a0db31f8da9293a22ebf69240d9db3a491f5290f79c821816c3f3fe5bcfce3a8d30676a74a44ab61c670bdd5d702be74891e712e39102e2493fbd7dd2d84fff8edfdde778e1dcdd92c234ab919800609bf4bd14b8e80f690f34b7c50a9fd6ecee3fec20cf3659de498ca6f100941e8b15fd9dc3660fa2c65e72db8248a46217126390693d4c941116bb0b32b16d09b0f91a8250f72f41b0d550}
\pessHexLine{d1711bd6b9755e359d03e0bed937f860ccff156336173b40ccc1dd8ee3662f6eed8cc0d6a1a937f80372c704cc41176417706eb6460c40361b231f30f2ff8e117319c7d8f7ee402034352da151acb9accd0600c3ca542b978aedb79de374702d66d2f93b9f1dfc3082300c1f3819838a253081b8853f77fec5db7f00504b030414000000080000002100b3b2ba157b020000c804000027000000416e616c7973}
\pessHexLine{69732f436f6e6372657465416c6c6f6361746f724c69666574696d652e6c65616e8553cd8a134110becf5394b70c9ade7b6085e00f082ae22e785824943d954ce34cf758ddb371fc010f1ee203f806fb0ede7d947d12abba9335e0aa1908335d55df5755dfd7ae1f0227587aeca6e8a27910bc654ab4ecba6031057e483e52e5fe97f68c308e4c4d559dccefc0126c8bbca106b6ec12c1805384756020b42d78}
\pessHexLine{da76d3bc739704dbc08d81f3d64560ea3051043c405603e1db0829800da34f021606624c2ef8085b97da3026c018c7def90d20581c207870be7197ae19b18368a5221a989f541e7b8a035a82178fcecefeecdf9c2561af24dfc31321db10bf92de964c1eab6a60772961482d05a61ea2fb40ab8e56c20d1f3d2ce0faebf7cf30e328af4f5d4c307b49ef4692175fd7722ec7bf0f60d60bc402f87ab7e358c3a2}
\pessHexLine{02f9b15150b8fe76a538a69761f62539501be55a9cc29b49d265c6d1ea2280cb2ae4ec1378d7c1e97d69ae1f0013084b3eb6baaf96b0818492e15a492a9416a32c5c1b3692bcd24423b5da9e8202af3ba977fe5cea72c5cf1f05fde2392623f363d3acd86ddaf4fa10a6f768657c212965b5498cc23f3baae8689dc0985abd3217f149188b7b402587b006f49340911d55f6a87bf0229d048aa4207e19d035b2}
\pessHexLine{0dd5a48a0939a90bd44fc5736224df68f0f0e9c41a496d261614d035ab23b2376e5455ec66a53dac32fa91b4aa6cb64816304717108de68a64d11492fa6f1ec8eb99adb50141dc7d0196ff9da8774f40f426dc2dfa0b96d818ad4b9312156bcca2e1d13fce0dabe00a5367ea62975bc3fba90f8ee12d5cece72b11550c87a19b8ec786953ed591923ae92d1266d1b38639d7f9c44166da2f37775deab5a668ae}
\pessHexLine{75daab4eab9fcab747561259ddf1ad92396ee0c428245afef3e2fe02504b03041400000008000000210048af79af950c0000562c000027000000416e616c797369732f436f6e6372657465416c6c6f6361746f724d656173757265642e6c65616eed5acb6e1cc715ddcf5754763d9c515b1c2b5ad052004ab620077e8134902004d5aae9a9e114d82f56777338740c641118ca2e091064e94d16f117649ffc09}
\pessHexLine{bf24e7deaaeac73c48ca92830089086166ea71ebd63de73eaaba755ae4a61287994c56a52ec3e779161b55a9c324c96359e566a0ed8897bac42f1dcb24fc34abd499329f2b59d646cd5e486d3eb952715de93c1b0c3e78f03371a4e44c540b25645cd53211a91b2a123955492964361346957a56ab52947551241a9d55ce73e2bcc602b38151717ea9cc2a141feb98644bb312cbdc9c0b0d09d352659590f34a}
\pessHexLine{192145a5e37355e12355795d89dc089516d54a94322d126506688cf3548d79658925e35895e5bc4e845f055f2aa9b352e8aa14f93213253a584d390bc5830f06994c5559c85889af3e393ede349437c7202f54265eaea646cf1ab388db6cb6def9cb5c679515f3b1ca4af54cbb2f87c91920a816e96772b9d6f2b52c9497f3d54296ea7395e6d8956b7a895d243a53cfead99972b25dd7af72333b342a936213}
\pessHexLine{fb4186a63c2dea4a4e134526618c79faf3449625f16150aa2aca0bde492aafb094a9a64ac28cfb0ff9dfda8023157fac8a6a2126eb9deaaac833c0aa25fd0cab0538b2c89319044d1ed955bfca935596a71acbcaaa327a5a574a9c90be89d006c6ab630d554f05b04d8eb10779a6da39a25c6f190891e4cbcfe40a0c7901b68239698311ff5c03e7385e60914485452b75d790394bc012855185c989723a3b7b}
\pessHexLine{ae12b8402cc1250d8a4e199267a0dd6050187d29b1a1999a8b0c46b8542258828ea538109fc101c5cdefff3214c1057ef2b7932fd46f94c9c5c5a9089ef9c66031c5d787e289783614074fb1fc172cea389549d2902eb4ae2182799d8908135e8065586c34cacb6198a8ec0c083dfd859840a01456898ba178261653f2f107e2eb0511220125e0bad8e05c5f8df1090f6427634f17978a6d288d12953c077e73}
\pessHexLine{93a79dc830883d8bbc0b03f23a8107cfc56b004c5e4c2abf1e8b2cafec6c890ff042cc8c5cb26792b5dcec7b5b6b3143eb8cf675f387bfe1c3ed78086b895db60c16f81e74b4f266119046861986364aae6077f1a5e574f092465d382402aba79fcc3383c041eda5595173f03274d65884fbc3f59649b86f81e0604b61cccc202063eb56cb1c0c239e593b2714df24f1524c57e2750c84f40c4c7b1d8a4fe734}
\pessHexLine{6330d70616a339622e7562e3e0525719482b30313e1fb364171611823385b8e9c5364050bc2cdf02874d4bc1548c024f0d76f9d6116f18339c655359c50bb1209517f8f95bf0255344e09353fe5922fc8b8a1aecc82adcf763374637e30d9af837a2047393d73c10772a059d807538199bf05226432743cf455056aa6890ae86e17ea8cb63d66d01f738b14b8cdd52a702d952f9d6d3015bd811f0e82d0dfd53}
\pessHexLine{139e40b0e0fb418eeceb9304161d60b7b951a99d11b970f33e5813f4755834b18cb63d215ca62b0c8c9122cb6d742951ef90c121648d382cded889154f1437dfffdd8caf6fbeff81fb6c97d946ab35a9db08162f64768678bc41122c62c7f24a1b8c09ae1dc9c6cd374f9bb6a16f05b76289b2ab124f3eb2eaf5b30fea00b3b214fbe6501cc1de5faf0af5ad38419aa8f04d1c020685e6b68a091c22874347aa}
\pessHexLine{b941c98421cab344dc7cf7678bed1145c8802b3d8f2ff57115d30eb7fded24c6e3e118e9aaf56b3b6624f6c7589062d81811b21ad208bbbe0d6ca391f37bd50ba3b6b303185b3aea45028f61c724cac9b68bd3827deb4993fe54eec91e69d20d6fece59eb7089dd61d40bad6f19958bcf0425e12f7b1e4ed5100e50d0a3e2497c78f1a3d1ad94c35104c2239210f9d38edc762a62b15a90b78ff1c096d7a2a6a}
\pessHexLine{2a8f8485c2b90333e25e21086b23348a8a67ab2be4bd2e62b78a687a8ffab1c37743328965a7b292418e1ee0a5b3ed7b42ddc7b2695f087942e097eaaa392d879b3e760ffcd9834e4efb1e051e1c40e25870fde720f4d1690bf53a10fcebaf77eb078c2cc236a3daa2045c697ca63b8f2a9f0ea0d6857728b15630b55eddf76bb764d3d3bab7550591a28f666f1f5478d9b2eb133e353627dbe61c5919388d29}
\pessHexLine{6da5d5390343bb07ea8ace008dfcf140677152cf88f56ebea6e4b2808de8d8050b410ced830eb5739df1482910d2f5cc17674de58505de6bd09922b8cdfa81074b6c189e46bd5bf0a9b3391df2bc7047109b9ddc8f7ffec331602734517f1c39281f18cb181f70647df665a10c9d6a4b7792d4977975c8f700828f465e459c837190e493aeeb6e1b8e6476eeabbfa33a3b52655e1b8c698f440955f2b3e6c262}
\pessHexLine{cc40ea8418922fe1544de90d3297e768005fb252d365c6b95a0d1218cfde8f9418c9d71df6d2010722d970b4bd1a71d8733ab207cb5bd10faeef53bd0eed705bd3919b1684d5352a8f7d2a275ce3921a978441e083098fe52320ba0ad3f641829d8e633060a85676f0a758c8f1314873285133a6057303750f0eae615a2751a6a26b1e049782239fc9a15d26741db602db21f0e4f476813315eb99da2ed15f0d}
\pessHexLine{38a6a12803dbaec309ef662246ec29376ffe24f498f03d8e0d4728da37c37bc8330b1114c4b6e7b268bdcc5b6649a8b0343dec14c68c68647df09b4c3804bfdd0aefe2c2a5ee0b5f79d1e1ed00939e88c9abb5433dc6e30b79f3da619f6240e60458e73be868fb54a4f682c03560662b70b2d7de62408617425e450bb10e9bf386af26a4e0cf1fef4d5e657b18d513f26a32f4053d47a137bf1357376fde58a5}
\pessHexLine{c7e2eac9c55bd09925759cc4078e6bde75b07e05948d3edcbbfd52070aeef5156ec2d94e87492933bdb3cff065cd7b759aad12dfc16bb86a4ca56693c0b451c2b67564b6a6076599a444454b36cb1602fbdacba852b663e0936c04178ba8502b1b7f649b765c7218723cb5ccf17a272ab21fa8333fdc9d9a5008dc5f4714185894a9de2d6e5b8e8de9da2d94b319ad6d7f9012b22cf3d897ba7e0414c487b559}
\pessHexLine{4547b1a6b8f4e12046e808321fc62d9fb7dc2a66a3f7c365f28ae686b2a5b645d6973c071b57a776e2da056ad63909b854df1fc13db228603f1882f10325193d875c3e8f8abcb400462dae68ebb2bba52585c327388bb848c4fd5e7dceab07e22e93f04eeebefb0d15fcbbb7455e445ddcb2c4c6eca708a0d96832dc7bfce84ea8368e558e78772f36be63cf6341da1011c74ebcb02dcc5ffef66bf759e44bf7}
\pessHexLine{2d9f030cf73d93c870a5ff056fb2ac8fd116e9993d4e9ba5385117a79d9afe7dc0ecb1b5cf70989a5b9d633b5f371e0a6c824a6abb6111759e6ef28a9f4c1d88bb9dcda69cc77b772336dc54a483f81a368c44d7b03bc21ff1df45c98d21469f2dd8f46d806f6c1be76a3ed73155aae52efbfeb8e04306718cdbfad466d30a2e8c6c1dbdd54c20f516c8da3decd81043b5ad6357eeef27036f5db84237e2af63}
\pessHexLine{126c5b6168c1a19c84b1703880d22d8fc4641da50eea6d4e719076761af552244410b76fbefb63375bf9d07ffa51c749b7f0a4cb89617b067227dee648ec2fe2e86433cd2f39abb5bedadb3d9f68fa35b0c9f3b457027fc367acffd7c33fba1ef6729a60c906ddc5f5a11b30da593ff72a858158e7600b75d03dd5dca3c81a36818aea9fcc51ec50646ae948a52104a7790c9ed3437f1c8f370ec9fe6d03040a}
\pessHexLine{ba945118a8e8e9d6c0bd05909b8fc43407a4f681595daaadaf2ee0cc2ee9148e3e6dfc4398ce63af8b5ad1d1bd2dd2fe2bae618e2b5491809eb5632c19a0e6ae685d043d3049616b7a2a7c4dd7623d0161e90eb89983728d0dc3cdc275aeafb870870f77ea57f170b433de6ea93b294411a7e88ce1637927dcf5425dd444b89635bdab5a55d505efaaa7906de12583b292868c151675b9a0e8d16c81c2b27d60}
\pessHexLine{0ed33cdcb25d961eb13f75a5079d552197fb9f6e4f39cd132a7be3bac350db270fba459537968876a95928797e9b9adc7f3f35537985881b6cd776b85bddfe93a7be7a4ba32b55dea6a01bf1b4c399d17db40da47dc585854c76593872ccf3839d42a783c1a5349adf88796b6fff1fcb473f41681bb84b73b53b6fe86c83513e3e47980495bdc3772363d03c8c1006db79d3c6f46c5b98f4cf68363d7b64c252}
\pessHexLine{5fef4ea82357ecbedf6ba77c4a4996ae6baec7d1d8cc939bef7fa04ee26398aa3442580f5115b7cf3ff850d3c4abd35ef0e85490b646ddccdc81257558d837836ec9e214819a5786d852eebd3deb5854172bf70e9e45a04dbaed9b7f36dfd3db6719158fee89ca14819e9eea364fa11796269dc45c2ac3e5621be1071bb0993a7b41f24b62c16da83bff450a685e7da15410f4f8d5cedc699456642b682d6df5}
\pessHexLine{de92e04dd880ddbce76037f6568bb998fe9f65a6bddab1fe661fc7d88d44cddf3b986fd82332c9ed1379bd36d834aa4b22ef66569f89fccb1cb7e7a351707705b6a5c042395cd669af2a72ea8efbe6f589aa6b9ab6cdbf8c624d3ede5ee28dc58b3a63e70be90956045f42e253d98cfedff50aecbf01504b030414000000080000002100c2b2c751a80600004419000030000000416e616c797369732f436f6e}
\pessHexLine{6372657465416c6c6f6361746f724d6561737572656443616e6469646174652e6c65616eed595f6fdb36107ff7a7b8bd498da3227ed843070f48d20eedd6ae41d2a1c08220a025da2622910a49c57fb6017b1886f575c0b0c7ee61c0b6cfb16f924fb23b52922d5b76d22e013a6031124be4f1787f7e77c76344962b6d615fb2746684890e958c35b77c3f4d55ccacd22f383385e6c9318fd515d7b38ef02b9e}
\pessHexLine{0a83b3226669f44c5a3ee235e5674ce827531e175628d9e93cdcfd08be321cec9803d35cb2dd018b2f780209724cb88681b263182aed28b292095cb154248c58009309cd7768dee0227cd5a534f8c0e23192b3a14556a688636eccb04897d647b0fbb02359c64dce620e474f4e4e6ea1a6cab98452b3d74a27fb243a1caa425a21474f24ca8edff5c0633112d6e0ab46d168d77d2749834db5c7e74a48bb3a78}
\pessHexLine{426a142987166bfa0527194bd38aacc1f82967492a243f289211b77024ae94f5fbaf5254ea55e3c7853ce646151a893dcbc75c1a7e2024ac99e89516bc237154657961d92075de704e762b0f53660c01a2d3b9625a3882606240197804cf112e70fdc32f210497f8ea9e4ebfe45f73ade0f20cbe917ef03b088c6596e3dbdafed1899b9121616a175e3934a42801ba3f26372000c8f84c8e70e721b9830d505b}
\pessHexLine{872be4c450ff0426e84be32091f021bc1208457bac54863b1e6995c3a33e5cfff43dccf19d8ca57185e976009c58512aaef84e3010f6399723846d9078bf7b35e7d11e7e1079e1ce5ef820e83dc814faaa70d38b39b87ef33bc40cc128ec0c3042722dae483312a804b6970b02ed255b12d3efe4a4415ba69c0c373151eae4d951d593db24635394932c06f8138c91f42931b80cf1e965ee822b78c1ccc51182}
\pessHexLine{0cfefe15aa679cefe39a1445989345c651af7c75069a7b4daa212d324ec3b926e601592c4442a2cad1a45cdb99277d86db963e0f964c9387ceea6ffffc92d9282bd273c9cfe78e68300395f1110bfd26513971fdf6afcd0c4fcfb633c4b42312be89234c686923d4a2c9422d241aa35a034129a990a0a1ff69e5b3d235796581095aa0e73de5ed8f9beb099cae01fbd083d744314f5373ce2fcf3e013e65b105}
\pessHexLine{e7fe60ded50e38a51b37af2f33eaf944248800590a84802857c675763a64b5980bc84c105018b091293202127e850f112a97e0b65fe014e349699e35b18a62df2b5c9b81e1d95e7ac6de4cc47b0cfd8a707f84f15ed38dc9ab0382a1c1fa054aa633386db0ec3616d66fe48d967c539729ad2690b2992aaccf38b8a72b53586e809205c28c0fc514184e59d35978a04a59a60b1341c677a9861c6710a2686964}
\pessHexLine{8e5c0d62b54c6065e64e95caebfc75c0e4c57e92094cbc4ade94c21af1bb1cc13762fea630ffaf05fa52321fa005a9bea346f478ac265ed4e528de8b7ae1ce0d61bb520af2d5348f2ef9c3e19a5c76c26d91b76db3b51cd04a0818badba2399aaeffbf2c7ca865c1796d7369a81cbac8f2d15ecb58ef43cefda4a2cbfff78ccdf56868d601bffdbf2c04c4b7dba8054b8ef4e5603942cb3e03b37550d2e149a0}
\pessHexLine{121aae7ffc797b44852b3a3ab5ab15d5282ec0b3b10fbe8cd9784c6873650307be053c9373025c400fddbdd00d1a8c108743c77125645b83f69dc2f61e02f73e42d7eb74c1b9d375c943e3306272e682753a23e379266e09e26e3a7355ad04667f01574ae3e0667be5485f2dcf950c88a45733e8af2def6d58ee585fbff98d4896d9698e07818223a2026c6ed32ff8ac4434d187fd6dd3bdf2dc78ab2c86aa8b}
\pessHexLine{a1b71746baf4281a034fb18177e8ea3d58e94f7dcf199998c997795dfd70a7327550a6dbd9fbf841d012f1d82585eba9a58e287fa47c9fa0f29ab843d82377161ad7073af2fdc6e4d01a8d8b08afe89aacdabafbc8589eb7241d35a0369480acba7384a80b491c8f99e148bc1ed37a98b684f352eeaaa5eb92bacdc4b551b2ae379f2b58e7c47a25a9a13313c7f5351d4def24b151ee927c8a456dab3d4342b0}
\pessHexLine{c45c556aead3dd82605e996843e2ab6de5a37a28a430e37aa3e9ac056f0d653f10cc351d702bdcd5174551bd787bd56becd16d44dd79f97190727f6edeac8bbd471271cbce701b82adeb9a0ee8722f11eee0c17cf77251609e8895c433066fdef959578023d76ab9ab42aaeb1adb2666175d557d93537656d5cd617933186372eb96d781343c14da585a5468b9b8f75998e8ae7ad616b8b73b31b84d271b6256}
\pessHexLine{e8ac01f42e7becada8dbd65fbf23ec56ed403a54f3e72bc6589e6bb147d585d77819e2debb033cf291d3e956190a4aa31e2ad4405b2d38505be750e22e9a89d4a0691152083160b12d70a4be48ee9650a1bb5de2a334767512cb180a2986826e9aa59970bd8ea43befcede1351dbcec5edb0ba8fe3fb5678dd7874bf478c55ca6eb3109709fddef65f05ff00504b0304140000000800000021007c6d982d960b}
\pessHexLine{0000cf2f00002f000000416e616c797369732f436f6e6372657465416c6c6f6361746f724d656173757265645265636f766572792e6c65616eed5a5f6f1bc7117fe7a7d83ef5889cce911e152b86acd870513b16a4000122b0c4f26e495d74bca577f728d16e803e1481fb561428fa9897006d3f41dfdb6fa24fd299d9ddbbbde351941419460b238849ededcdcefff9cd2cf3f9422ac30e4b5eac74ae932359}
\pessHexLine{a64a1871581432e546aa23a994484d2ecb13c1b341be6dffb1cae75cad5e89b954abeddbbf51b9f0bb5ee41a56f29417c96f4a236642bd125c574a64a7292f0783473bbf627e8501537229d48a555a68264bc1b81225df99f0f4021ea735dbccf04921d8542ac68b82295e5ee8819cd21f453e35b0d97035134627ec9b73c18083590efcb28595842979a9192f3336a5e554ce1770d4230d3ce199037dce91a1}
\pessHexLine{cbdc9c330304164a2c7359e962c5d27341dcd4ccf26206f4cdf93c613b8f06259f0bbde0a960c7cf4e4fd795e3853d71af0fe44294cce9e65ba9b2431499adbdb7bef2d5f1d32a2f32ffee4905d6d4b252a9d096e891ac4a9397b367652a33f8ac17be026d18cd02370005067f1ea64043b3e37c298dfddee2f205384d9197e225685a7717bd5cacd7dc250801baaeacfdb43d6e30587295d34a0466919aedb3}
\pessHexLine{97e037ecfa8f7f1db268c1c010b0447f9d7d2dbe134ab2682eb3aaa834831716c3d1fafad908d71bcaef8c25f1038b0c5f08f8e3790e7ec4ae7ffc0b7d5b0cd11977c85de65d87fcb5ee77a1983c445686090eb216abc1044d82bae6201df8143702bc6bb162e09de8485d1f269fc9c4d4933d41c7dc67874af1158b8831f69fbf31581eb2fd83016385306c8186816d072cba395613daf9342f9d9e925da040}
\pessHexLine{b413397d5eb26955b29c1d7ce97492c7a06d856c0b38105fd9659128abb920392277aedb3c1cba9523be80bd4921ca19840b186b388493409f20b05462ee651b8b376c1f18602d619131b2305105917afc3921b532eb1c0be0caef1f2614c9a089c90a286bc83a9037204acf8223e28d14e3dbaa0f581f0d064073898ae09309e40396d1c1ddb049321b5d8ed9e62db4f29b0a43e35de97df19d36f8687f3dba}
\pessHexLine{93537a52fe400a8bbcd7f5bb065802e541177f4a9f96ac116a4e3e1b4de4d5a9110bb05d56730656b2b453b09f0baf88c3b79ec84d0eb34c614e30e086ecf5821cf815d717c73c57d631e7dca4e7deb2673cd94b7693252f464f284660c3ef5989291dbc0d3f6941cbb9c0408245cbca96529528f8a72e172432bd076f4636e1a370198891ecee005dcbc290a4fb193fbe7b25b34eee183a0a562bf8d25ee2b5}
\pessHexLine{8d9a4149f6e0df5d8c9eda98deb5c9a0e33a39dcc3b2f732dcdd8d468759f7f36194d56eb51e8843ab5dab0176e07414540432058bc29576903694ec8ad5e52eab3dc369d6c7aeba6467d73ffe195c630c0f2bb146c85218c1d6f49c9733c1c6982db895f184b8b953eab06bce08bd6ab627daac19a416d2621c66b548eafd03a987310bd8214e3922997ba4b49b03484d8bdef811573c356c5b10f9f2e6f46c}
\pessHexLine{0d3dde1e00b6403ee30a51902c8a5c03450837097c1966e5e13d15ee35048bbaccb5204867a396801dd4d719eecb353b17f072912f05a1322500016635beabebb1d32ef9710e3af4c5d3d5e920fca2ade1e7929f92720edb687b820c7cd6a33e804d42e9241545d1761176fda79f51493ccdcdaaa67999675008f7d924372f6d510cdff96c97deba04acf7140b45e9a2b9c8e7b9616f98f271ddd47b9ffc0f36}
\pessHexLine{57ce6e064e8c440c9500c0cd4ec14d9eb008abbd7516676581a61c36ee45eef4169fd3b708a1b4353730fe7618ba20098abcb9f475e0ec7fbbfce593f6644571c55d606dd13c445aece98d2dda1841ab80680badb889ea8657c848ce6084fba368091e8df8a620608b96209b0c19e5c121e8b2006e5e81ada26e26f526aab32661201b310e12dbe8048e10076a68131a4c39874aca16584ab9a6c7e20a6c875c}
\pessHexLine{7ad71fd45d06c3c0f2140a3e1105c050ea802874fa5a2088125faf5ca460d2fa3f0b16a2e613c15aedb01212fff6c036115fe0faaae8469a1d3e823a76031974628c49044e63f208ac13e71c321f852381e49b0af31d02bbaf6cd3a3dbd5ed7dfb7e279cfaca5e5f7da3837cb06ddc8064d66b60bbde3acdc5fe85a6b0de53b076c21b8715354c6fdd925fc3bcd8268a18cc9ae51938968e9d495c7e184f0b6e}
\pessHexLine{e0b3bb3c87a5e75549d531c146780cd56b4487a5b29c29b647dff962412516560ed5ccda774a6d5a373325ee2036b5d1043bc59571914f2be45950e8b1ab8cbce39c107e82d78121ec7e098e1d50d39d28fbacf6e786217a0ce4c740fb5901c9e4f1175f92926ce859fc466739b92d6f2835344f6e24d1332bda06587a1a7393a717507cb428601ba54c4017d4add9d1ce44007600b9d14ed48d972b9b236bc8}
\pessHexLine{3081bf5cb34db3066c78b1a1de1e78a8b36325b34497c09ac4f8df3495c8cb3af1faf35c15426bd42c74ce713b0e0223902b9ef917e280c951bbc14c797a2e3237e009ba46e87f68d411b46e904997be338aaeda4397f51e0f3a4d78d26092b7a4adaa846c7e7124b509260057da4266dce6ba32d8bbdc89229dcf4a91fd5650e57c4b2dd567516780e43af0445773dc88c823d9a37982a50800103c047c20b0}
\pessHexLine{963b66984c2029da78b9a278c1d4516aa3aa1439be7264224f636d3f382f05b493084fff9c2ded8bf1e7c3f5fe2fd4b7c3d35bb52e2129edb30d621fdbf94be69109567920f4fe0f6c59b71cc0513327e91228a4bca8206fc1214b64fb262bfbfe3ff019972deb83c898c171cdfc123a89d6a8834e74fb7b0632e129f16662bd8fa84ebec84d8cd9cdaa3946cd8c7aa62b4f7196798f3edc40263add8a839cb6}
\pessHexLine{ea39cc114985339807eae62d99fb8f6188bdb07bb43ede400487e440addfe274db32dc333eb1533e2234bcc514a569153d0cef712b1f1a566bac51b9c2f926ce580834bbf91a5af2541870e6a86cf544180df0c6f5fbf7fd293466116ea960e37b86098a6051dd18c5f0e431dbfb5d082aafdfffdd2aa6e7458d4924e3d8f3afbdb8612284acb731f6ede74124521767e32ade0ee88d65a31f5d530b8e51df28}
\pessHexLine{b33d702d7b1dd78f8129982ce71bcfad19b66761f87fa0c163d374225bd40ddf97cb661c462f3718919442ca482c457c31d96b8fc3ee3d48f379f1c184a08a88d02500305b06f8f575000b43fce661be6f51b87198a999e23dbe1133e9fcadb0523b0cd3822e8eaacd141daa56ef01812e26c70d71a03c0b3a71ffd848cace712674aaf28970a02bee80b0513034b347e7faa5715acddd15d1369806bc5dfff4}
\pessHexLine{8f9af3b83b7de81ce91aa2e6b8eb9ffee9f5000998acb8f9cc193176604dde564a2f3abccb05479cc740761430f312a70b3777a341a54190d03854acec95559bc7fbb216327621c4c232f50b521465554a9941acdbc586676c69ec637c107acbd71cd6c49867d9187ac273c392c4b3076c69a19694744f84e1186de4cbbbadb462dd066589eb65e02df0063e530287c7cba6f0b6cbe77a960aadb1acdbff2d48}
\pessHexLine{31a88d84183b0a809ecefa6528bf8dd8b19f05f029647c678490abdb1a24505ace96cd84fffe097adc33b2a7246187f7f60ed4f5b14fc0c3ea9ed64a16b3cd3b6c0e8c491b3e48628bc5086b8d71aa307293208fb31c680defafe2f6337c432f8adc8cf3a9b6bf3c9017b0f6ef7f85820400b8a7f518bbffaceb8cecdb38daa00efa75c970e46e9d67ed8e3bf68588a6f408cd6c85c2a122ae3473fd416a677c}
\pessHexLine{f8aa013b1500b800fd94766ccf2612586ffd34e3a6c16430beef20f75f3095dc8e961e6070796b68f550134e0ff8a3b029f7dffbaf0bb68f33d6ee0d3ee48501e5b50702b8245e4f1e06c1c0e934cd7a6bc0e87f25e0856ccd70b6a34a3b53ea419024902ee8d7182ecbdb22727047d9f6eb648d3bc653290df05a9abb57b64d3733ae06dde16a06f317c9d6bd7589a1266cbfab197de18ac5c7b99cb96bd908}
\pessHexLine{2e6c9e5798b984aee0897853f1021dce5fbbd0c8314ca0f60ec6dd5bea3cab44df8dcb7a47f829bfdd7083d3b1defa2d8ee3eed365ceffe6650e61b18f78a1f3e906e7ce373837cbb5c658bf5cfc3664ac009dacdea6f3fdc7c5130f3480fa041f3e387cb034a2d654762df977dbd1a6977473f198c7df0f9d2778563a3ffd5b27da4f6430108039e1ffdbfe40fcbf504b03041400000008000000210065dcda}
\pessHexLine{04a4030000dd07000030000000416e616c797369732f436f6e6372657465416c6c6f6361746f724d6f64756c617244656e736553686170652e6c65616e9555cd6ee33610beeb29a63709d868d3022d0a635dc0f959eca21bc4f506e8c1480d8a1a4bc452244d52b19d20400f3da40fd037e893e5493aa424c75b37417a304c8af3f3cdf77186a231da7a982826b74eb8fc542b6ed1e3444acd99d776868cd7b3}
\pessHexLine{c94592bc3dfa06ae6a04ae5be5b104272a457f4b2665c1f817681d3ac00de35e6ec193a1a1af6450a27208b570146d9bb0a5474b47652954f5860e9d111ea33d67ce43817e8da84078077ead41b7deb4fe48b275b0e556182fb472391cbd4d146bc89d7184e9f9e7cf87d8af6c44f0abb65fa259926843a13f6c0b2bcaf30df236c4828f544e85f63d13f654131f4ec4cf6701f789e8171359692b7cdd7c62eb}
\pessHexLine{2e4ceff601592985c293b6acd00f5f67ad9aa1d3ade544ca54cbadd28d6032491481a424ad67854470c843ae2ee0a964ce094e560efd42c742a1611bca607d818c18f9e1fbe3e3e384796f45d1126df350a904612d962d1714f21a2e74d94a6623ea507a6e76e9f74bbd6042e5519b3d783058fcd232e5db86cac80be1f72cbe8636437e86c6d7f063c095182b6e58a7a6b6d8444517a6660e174874c3dd0446}
\pessHexLine{70b535780ff3f742795ac1e41ae667c8451908395f85fd9d81151912d3905e76b926d93d8103b8fb190a3a7afce3af7b481de94f1b03635865904e693d0dc9e80b9965308a2ee9f92a6f8c85946b55d989ad205db60a2c8c7feacd6d671ec2e56edb34194cb33c021ec3b45b8cc6506c299c6b0bbaa42b5ad925a93914da749c2f229f0b57332a2c55b10a824ad8d62e14443dd0ef25e93d82b5cb6951f9faf1}
\pessHexLine{cfbf55d6a15d0a4f27ab77dffdb63b257bd237c47af81d368f0f0f6bf766f36ed53bd4924ed22975149651f4dcc43545275a9e12905c9f28eb90a72e5e74736d933b718bfb8e3da192aef9796024fdcfeb04eaf9b04060eba223b78371785ba324813bf208340542a8fc4191e81654cd1b660c058e6a6e829a07c13e5e1224ae4b8cd96193e5df66596e2c52bb9530bfee63d1b5e243ef5d1a174a3b80851b6f}
\pessHexLine{590feb7e771d0215b761f74cc1bd49194c024cfd1a989a60f68ed31769be1de8a4994549c8a766370861568ea83b4d6ca0de39260b11424b5b8242ee19011befcf844b2b2a414f415e8baa1e34186a0568d552cbf27987beae13cb14af29796e5a57474f528a1e85a7067c0db8ee9ec60725704702bcc0dce286c9b6e32f1b7820c1948bcf1b95f0ef5114489a9225af99aaa859d367c684791a130616b0c882}
\pessHexLine{e7d753e2e046fdcfdb94edc6cc5e20588419b386f9ae8aeb24a1a3f07bed73f70f504b03041400000008000000210080436d7bf00500007e1100002b000000416e616c797369732f436f6e6372657465416c6c6f6361746f724d6f64756c61724f757465722e6c65616ee558cd6edb4610bef329a637d2611847850bd48d0fb6932005e2c48d0304a861132b722512e69f7697929520400f45d0de8a02edadc8}
\pessHexLine{2540db2768cf7d143f49bffda14c4b72e22297a2b50159e4fcec3733dfceec3a2f9b5a28daad583197b98cf6eb2a115cf1dda2a813a66af154e4e31cd2a38625dccbadfa419db605132f6a21d53e93dcf3eedcfe849e679c643eae784a8de0a3fc9c6492716872fd2cb99872490a4a8227b548a1864ff816736a383b2396885a4a2f57924ace642bb4a30cee43aa1b95d7404129af24a7112b8a214b60526927}
\pessHexLine{16e1edbc4af93934921a5ec711ddbee355ace45223a7c3074747abd13d17f0c253047266d43caf6e78458fe64391a70fce79d2ea75e9cb4af131170f592ef66ba440e6fdd7474ab489025c3a640d172e39d6d37d8d772f775f768b31d0aaac7ccc66745817f3aa2e7344e51c3de22c2df28aefb5e998abe5b7cf332431ab8bb497fe33abea79152203b256b121d22d79a2015a08fb0593324f58e149ae629b49}
\pessHexLine{2ad939fc0a35e40ce9dedadadcdc5c123fe3c97ddea88c3e85d0f350b75af0924abb765cb78a8b78860a4a7a55d1365d7cfbd36bf227f65b40c74ff8d75cd43439219fe1e543e4a0a28b373f42fc2e203f6bf072726f705ae1e1c05979841fbfa8f1b84cb1e8c051e25033023ecb61ce2b45bea5da635e8d81751204ce4996af7362aa70430f453d3b40c040f6dd3734e9075490a091a66981f4caa6c815c912}
\pessHexLine{9404b1d3905ee89cecd52da8a94399bc573d88385846076e4d43effeaa336b05f355e708715961e18eb68dc3befa4a32445bbdc875c8c408e500d62c0f08b5d8a1e11ce60538782ef5a333ed7ac101936732b2b587b1532db5e6d55c3ac9544bba7497ee6566d6c13e3c83fc5c4685b171c2420b3bc487c6a7667b04f70dc346c3aa417437baebd4c5cdd40750cfd814ed08cc4760a84f28028229d657ec8c53}
\pessHexLine{16e25b2aea86b260910742572b1b467555cce958ab84d72724b6718465383da156a211bd07582c1b54cba2ebb0157ca400ad00ac052a0d25a9abb1d815633a14751a8da4b25174664092693b61ed6c0cab76124cb8625708bdd8ad5b62c7967a382731a3638d22343ec3c7b9540647cc1af49334d6be4f3a7b99bfe426937011b822ee182ac0f3c5cf7fd20753e52864bcb134d5709c9f5ba273b8e08783d82f}
\pessHexLine{88c167a50e6197f845e83d15c05a40375bf172b99d123dca5f591cfd69b031347d764fefe2699f193a57001dea7c9d7c41fc9c25aabf5cac131729c12a493efcc77c129b0a9b8782db8728324da71e2a0608176f7f8b436ce8300eb1a52fdefe7eed1684b84d781abb71cbc8b74d2ac2884227c3aebe6455b55c25baf8fe9ddd9aa686ba560e332648b948528221a24d07a76b52139c0ee81e0db63edb189c4e}
\pessHexLine{37a073254f10aedf43176f7e58ad5aa86174a56bea06e1ea5914db5ed9b50d746543aeaeb1fa8e66c857d06fb0067627d49db16b3be0b476609aa7cd8731bbe2678d9d3956c0e3ec72aceca1aa4986511ea18d565c4ae72f5837790e7176c000dcde31c93048cc2e71d3271eea262d570b683b0346c39a2ee230c1d10cdd6dca0a28871fd01b383d1d5792b16accaf0c095f8f3d3344a2518d53d20c67309d32}
\pessHexLine{f32a884a5d2aa83d35c704fde8121304a6a7a18c747c6200bf4aba73c7d3a63f447ab8b0be189beefc1a730756f00e7a5ce2e97c42f4d71f6e733d612a7a89146996c656b06266611a18d6a8275b8415e3d7472fb11a6eda5b52c5dd6fd0d358cce6056facca7567237ce23cf6b187a37fc991c89d276e7888885cec3beb0d9cf242ad6b126d35ba7abc5d5a639dc0b33dd804e0fc85fd8793f71c5dcffe9fc5}
\pessHexLine{31f706bd178c956e2dab962a2ff9e50525e2681a2b0b6feb74e1e39760c39f98bfa7beffb9f97267b0150437ad2b34f24a090d4ee24e365f3402df16d2542aeea4819da65eb7b5253a0c46a0515a59c15c1f7b17adc95283bd8e1c939655aa2dff5bfcd0370a97443dd06fc89647d6225c90e58676ad64e8ed8ba2a154f994eb83018e1dce177557dcaf6cba9fb55534ccd50aefae8d0c21fdfa91b8cc85f919}
\pessHexLine{aed87267f31f10d672cff2b3234bec797a56e91978c3ff36fc0d504b030414000000080000002100c9f77ef733070000f61e000027000000416e616c797369732f436f6e6372657465416c6c6f6361746f724f726967696e616c2e6c65616edd595b6fdb36147ef7af387b9abd24ea5a602f59b32197162d10af5e53a0c082d4a025da12424b3249c93182007b1886ee75c09efbd287ed6fe597ec901465dd6c}
\pessHexLine{cb5eb6160b90c016c973f9ceeda3124ce3884b380e095b884038a751e8722ae93163914b64c49fdd503791411476824d5b4f126f42a5ddd78fbc8411fe36e2429e12413b9d47075fc0cb308dae29489f02e134240723e25e530fbcc0554a085f40104aca63944cd41301631e4df58188079300b577d48e09e540420f443009f1fcd468c3c37182360e5e0a070e1e754232a522262e85c1b38b8b75de45310dd1}
\pessHexLine{3a2df805251e0b426a1cb24fd113ef58d96c1f3c27013f8dd05b112811704643414f82ecc3319ba0c1d29f9e93b991fe6231e28197abb4622e244f5c99705a5064207b9d840518afcbe60c7cdcd1a7d3882f1a8d7fe3732afc88797601a5bda6224ab84b050c484c7926bbd309111774249164c42808ea2e2139654488c045d40595c328d6964fc90daae172448914f0f89bafd54f65c36bea9ed158faf0582f}
\pessHexLine{76621ea44452f0e818388d990acaed311cc29b454cefe0f23946153fc1f1155c9e5137f0942dcf66eafb6d8cdb1046e8be32e28f7b77707b0d237c7cffcb1f771dc09fee00bf695020065ceb419722d4f87089f8f2bc5a9de19ade720403477de89525c0e1114abefff0a75adb87d102f81c2ee9ecea5b3c465c89a7a244226acd6b730c59f3ca2c21a14ca6f71ffe5ac282091e713ab5d00cd1bacf101d1bb8}
\pessHexLine{8159c24db88a38a19ba8c645f1985af849242321f51efcc2c7ac1c7e4fd507744363202a13522d1d42ad3e9d0bbd12e21ed5100255ea87a0b73b2c4829dcfff611b057c43cc2ac16413839a58c093c60bc8e4d773984932862cace316182a2277a59d729a0e38582eea312471b3888d8228ca601610e4d0983f0ab27ef46ba044f0229b44dd9b91f4d3cb1c09c51206be77a394018441ec15c00c3cac2ad42a1}
\pessHexLine{43c7e8568e6cb32d6864e154e65c572fa926a1570d88394c7633180c7a8e828962c7bcc494716d55bf8a85b2ce6a3de3647e1a25a1745cf517c528d13de7c95d0fbe1f2a6b3197ad5a95a32d345f5553c0a6ba96a384fce7996013c0625b7120db7b04ab6261e3394e427a232b012571cc16853a2ee73e8be69f41e69fa315cbbcef532270fe78cacfbc1de8feb5b106b434d8b512663004061cc64a988250c4}
\pessHexLine{2c9020a684e163eab5280fa63d99ad159341825b4db1a8bdb36ad0571d46fc8937c4b138c450a0f7189f6b851ddbdbe33d070f4ca4dfb345b62c12a3cc94c8cefa869b4a08b57cd20232e8b72d1fb3bb523c2d72a05e518f0e0ee08dafa80a43b282ca2c3704cb0d479c84ae8fe328c18a25457ea97927cc919a29183b022962c176956f378e168e0ce9c00f0462b750fc9232707dc227281345a89d82f2947a}
\pessHexLine{9a68aad2b6aa6fb368dc4197e0271cdde8f5fdafbf6711f2d5bc96914463c9dee3a74fdea990ac2c57454118b2be2cae47f5c0ea29e620f94ae22cc478c42718511dd65631d633609de4a13e1eaa8447e9dd1c6e02e84eb798067aa32d876eb9c316d77a9a54743a369533f434f1794800759ee6370665eecafce4d81df40e9ba202ef321085987c979984fdace4f6f3e9b5df24e6aadcf4b3db89eabaddb475}
\pessHexLine{a9a6db966abaae5495f214bafddc1475a570e24a8b4ecb0d3e6d4b72d20768ed55d3345b4ddbf5f6aecec174452bda20c2d0db0241caa65a8d26552dc40384eb6b2aaad65dfeae3c02303f56f6ee6552e816fea9f2a2909be9ca4ebe22340fd1ca1beae4ccde0f66392648b1f09283cd38fbaea41f22f1ca06303a6ee7142ac79519b6857c55e3a5fcbe7fff33dcdcbf7f3f17fb374f67ada6a511bae5c45c01}
\pessHexLine{b5b97f1529ccabac8f3a7e30f1358f41b69d5782c6a1b14c1f8087e189ba1a6da03143075081a939c95aa6dc5b99dc67058aff3f0b6629571b20db504a2d406f984245a5cb11745520444dafc3c6112281c2d54b34f30e42931ec375a0d8c548e87590f0c431fa0f3c61a84413251266b46984b67a40a47983371d05349448aea668893a1f8df582569f889c1959730a833dcf86cb1fe84f540d8cabfab4ff68}
\pessHexLine{a7fdacd594afbfcae856df423a03ac3a0c6a8159e936665de91a50ce75aac1acb73dfb4ab7665f694bf69566ecabe613128eb72a4ab38c8e35b4f4322bc37e0db32fabf976f45d3db1d3867d75894b16971daeb0b87f23d836a7661552d7848eddb4baa2f6cbe378bfdac0f2295ebb79648a4d8334b54cf08680482542bf4ea5f98dda96833d7bb6cb7b309fb2d69d4be778b975ebe392277419b392393b5c27}
\pessHexLine{b7b248c7ae0c40c9b4752f5dac33e6565df3675568a6d9eb8d2da373befd9b9aad6353bc38ad89ccf94ed7fcdde3725e356bf55dde38d13622d5508c255ecacccc3a30b3aa3e946a81e9ef7c9b6a8d489ac5a7a193ae0953ff9f30faad6c2b45abbfc2c835b4bde49a32366d5f4ea61eb11733f5bf3b2417ea5a9df10e1dc35501db91d637b3404be57664823bd46a3bc2b7393d76e7c49f03124d99d70692ed}
\pessHexLine{886f056ed35e36238eb777f5bbf19fbd7f03504b03041400000008000000210052d407037d070000601900002c000000416e616c797369732f436f6e6372657465416c6c6f6361746f724f726967696e616c53706163652e6c65616eed594d6fdcc619bef357bc3d6519af29db692eaa1554b225288814cb965201155462969c15c7e20eb9fcd0ee5631904360b8b72040cebef490fe82defb53f44bfabc33e4}
\pessHexLine{ee50da5d2b867b4a21402267de9979dee7fd1c4a8df2aca8685f955556a848a4c1d7ba9217b2d813aa38144a7bdec6c33fd0b30c72a5aa54a6291b529548ca8a586951cc2897e292864aa631c68bacbe489a7975018194b0739ecbd8537663123aa6525d6819d3288beb541434c98acb619a4dca801e6e785a8c64998b48d2d1eef171f02cd351212bb99da6592400f3a410d1a58c4fb1c888795e29ab30cb0d}
\pessHexLine{ba9198ee4b51540329aa92befcf2d1a3475e964b4dcf525196aca167dff7678342c5bb5319d566a1a3b7ab6d337c5c157554d50530895c16870df0e75297724769fbb09d5e40eb2a1961844102592c8704a071b993d5d0fb7a9b36e96496cb37d4dbc5e3e2f86d9f7aa91aa90aa3373ffee2d3e6964774f3ee074a582eb0169af5b12ea84b712129f103d00213c9f8958cf80cbaf9c73fc96ce239242e8ef73c}
\pessHexLine{18262be488f24282830fe0b9ae58078c1ee06cdabd92ba7a43d73506be6300787600bf015aa29ed2a00d46dfa47a353a56555470854d979bdd7672d36ce5cc40e516b08554fbd41cbd458319c4e15b4546099ee45444157b41984a6ad134c725fe82819160a7640276d6996488916dba79fb33edf8cbf495224a56a9714b85e6c4a1839d572f200d3378f844deb6ca5e0754ef45de805b8a67a88ab25a016819}
\pessHexLine{e97beb489f03da5bcd77366023d3cdfb5f55fff5cdfb7fb1088f27e20a39404b7eb7a0543b5a4d321eb5685e63344a848643c3680bef5677bcdb00848abd91a8403ae0011c84ca3ac5e63441e0d1f754662349216d7d659d3490a3bc9a615c33168cee35fbbfbeb3bfef840f30895296770e79faa7af90bb4639344b6774863dfbd0a66fdd2d54c361df39b5ffada882bfcb22c35c1f592f2c653a3cf73cf663}
\pessHexLine{37284d3aea26900331f1bcbc5057e088e6419b00d32b998226c743cef6600c3cd1f6399d3d97918ac52095bb637ebfce397ac5c4f11aeb27d7dfd080f6e9b0f11dea1de1e988f7a79c30076761b7fec650b28fb711ceef38ce5120e19374b8cc738e4018a34486b2426c6eecb042a567892860914fa2d33a8d4edbd4fa5bb5892cc053579d85c43c3785d4732c4ea1bf46e7a30c11d1493eeb749ecfeddc9adb}
\pessHexLine{39b7aa2fe1e4c37c706e6be54d8a6b5e767c9b4bd6b1748ba19cd519decfdc7b26abfc06738f571b7cff032abe9c8f8c59d65f992417aa2dcb922fd7ba874d93f472857bccb368881f7bb43962053dc7725c4b1d997838b91745bd69d916e99346c3147461a9b16a973a28e8f8853faf60dc694c6fdebd9b96fd8631b3c9d4374cba0e6124911fa678b62bfc7e8711b323a27feaafa38dcf08ca5659a8c0c731}
\pessHexLine{345eee52d9149c18fd17ab00494ef51843525729e7745bf387b5b689bf1384462eca74094458aa12481830b5866162eae23033a8d348ee8eaf9ad1fffcbbed2dc002f41fcc4c25f0db49bb4a254d99b2157246c9ac19582c9e518f8d15e039646461360c793c84b0df9403a71b7dd136d2cdd85f54a960fb3d3152e96cd13da49ca3c289e9b4ae514f3a9121f0040f226d3cc21a3ee1a451651576160f1e3f7d}
\pessHexLine{f237dd9839e65284395392c86ce5bbc69fc05680385055d935bc5de84caf730083970401865977c7e48d818c9cd7b1caf1c25a96e68892a82bc2f9d57349e7e00b176c952391a62e5b071fcf57a231f1c513944acd621c8cedad814f7955ebc03c9068a333e3e83cc06fcde7facb299fcb1ece991fd3d9b7f2af706d1a9f534a05d24965d92ef314ed99d18a0a1977edc2e78dd7cacf0de578c0e12736f8f20b}
\pessHexLine{566031183f0091608fd1aef588751b2df58265018d884d65854281cd5d6b1da542a355bf6c5cb377db921364a26c1266973ccf782d65d6d1fedc582b0f2ee52c1873576c1f2dc82b1968f91937c9a1fbe339f9c385ddee3ab746e3c31b0f1fd2897bc306243935f7ea412134926f94642a927ddb13dfbdace705724c51cd5080b22b1426a54b154b9378db1d06728838e1eb962ef90b81d217c4be93d5555e73}
\pessHexLine{019bd8ab3aeee630415d713522beeca29596a738f6f49384d6ef2752ae17cd4b6f49f20f0a5437f6485070f0a0a71f3cf63f7fee83d88d8d656dcc9b79cc0c66a1bdca3859ca3adc7ca692a61b6a8ffd5ac39efc712588b9cf906dee0a1e6f55452ddb7a67ae729cecb6d6af0caf445a4bb3de9cd494c36242672bf4ecc7aa92a11ca37e0f2be0bef55e9e375b70fc1e39f17bffccd229c908d2f6c262fa7711}
\pessHexLine{c77c99b37f70a019c4c0a84eb952637b3bdeb4fb651d453c481abd55e8f79bbda953629681a0c6615b17425e58c22d7735dcb3582bf5ee49f513fed6f1f144432671999e13b5a46a3bccb9ac0581df775b92c5925b0a43ddfb406c20e9fecddb9f5a59febc230d0990b4ca9f7b5dbcb6bd1baaa9e9bf071db88b8b5a7f79efc80097a4b836effe3fcdfd4fd3dc1f3f6f045e34c5ebc5952c1229e2605ecd58f2}
\pessHexLine{81930f6d426c9c76455af46ce2e083105edd72659c746580f2f7d8f7bf626100576b3f0a847df71b06576816682bacf1a0b6e76cfd26e4b2fc897acfdf672b793702d75bce37169b7793d8ef23b698774de603de3dff35f15f504b0304140000000800000021001518bf04e9030000750900002b000000416e616c797369732f436f6e6372657465416c6c6f6361746f725061636b696e67436f7374732e6c65}
\pessHexLine{616ead56cb6ee33614ddeb2b6e7776e22870a6330bb71920130cd0a22d10240566510406235ddb44245220a9582abae86216990fe81ff4cbf2253d9792df9ec7a25e89e4e5b98f73eea575595917e8caa8a2f5daa7d7d6648e035f1585cd54b0ee9683d286f324393ffb8e647ba94cc69e66d65166ab569b39850593e782b3c03939bba4e0344c94c9a952d92336bd78719c5997fb34f91df6ae07c647e5d8b3}
\pessHexLine{092a686b486540f7b86d4dd192363a6855e83f6188bbda28d7d232a2d0d9796254c91e2e986ededfdd1d467f03ef08f0dafae0135bb1a19f4de039bbdbdadcb2b7b59354fabd9f58e50542ba71ba143737fac986ab18cebec9bb1a590132a99c7e5281a502d67149be2e7fe176ca8dca020d969e26f4abf6815e3efe33a44183e56fca3fe273a6831c3669c1661e16f4f2e95f5afa7e35a44942f80d3a381c50}
\pessHexLine{334c2fe8726d7f3aa6c9253db430d326afb358ba86e66cd849b98415dc5aeab080c95f647441976f295352591cfcf8c35b72b3229e65d6787ad0814048417a01c3e87d6ddca36ce1785d56a4024916fd494459b29e2f82dce9318816ea89a9408d1cd2150f4733eeb289b88a6a2fe1afb1a973f747578c1102047e44bc3f24a04479a79e435d1d29ff7abd4bc2cbf3dfd4bc3c3f377eb4aa2f823b64a3f169a9}
\pessHexLine{803baba5d628c3eb930d1f17c3618a08635a6f4e06b9685d0213eebc907784af4382ba4c5797ef37fc34fbec747585a2811bf36868d05770b831406705b1c0bd18764b8b56fcc41b2d0da41a69c9e5549c4ced6c8a6f9ac268d881c4786227ae831aed685cd29330461d92aa2252b782615cdd47285bf25cc9183923e97f212a4e07707d5e9bfe2bce8c19fa72331f62b75305fd6438d4b984405551fb04022c}
\pessHexLine{d1d91496961ed1260eddd95bdadac82c2ad9cd99d0f82e0e973833729ec5717487e65f2839ffaa5026b28f3226df2a8253ba3819dcc1894c9e54bc7d00d1b28006a4a30ff431864492643d467063ea57014e2ba5f3ff5dcebb358861acc48bd62a316a8b43f1465175ed85adad66ebeef73dbba59a1d2fa315b028624f0f4262a6b2055893d7030ddeda1af9689315751e1b5c3bca351e9100fa31f34bbc1923}
\pessHexLine{cad9674e5718f6c94c7391fb51d4903c49dc04a78086989d4736863917f8de113d580c1e5f3f04c7480a6f8c5f0b4442d81288bc6913bab5cb8d1668fc0a8582d987a84f58a455f770a4e17477df836b93e364783a7eb321598cbe4ab2eb1c1e136564712f503ca595728c488511d7492bd2fa0a8a3c76bac76d0f84bdcffe15489153c7fa74231e015b61c4c970dd03d178bc5da7e3111e2ddd674cb7aaf9bd}
\pessHexLine{64d6bf11e3d75fc8af8b73159f35312edcfd5245fa59bcb110d1d666668b7cb7ea1b2d3384f70d7f44fe03504b0304140000000800000021005b10a1cb4e060000d610000027000000416e616c797369732f436f6e6372657465416c6c6f6361746f7250617468436f70792e6c65616e9d575b6be346147ed7af387d28c889569b84d0876c5348429b2ddb4bd85de84308662c8dad21b2469d19c5f6d2c752da}
\pessHexLine{3e16fabc5016dafeadfc927e73913d76ec4d682078a433e77ebe738ec4b495cad04ba18d54a26075fe7563f884abd75df39a6bd9a982eb2479feec13bae24ae31a6f0c89467365347ec9549ccc4c9251826b926362d42ade32c54b527296d35b5c68f8dc249e896e396fb56393b5bd220d1e94ec26957ba9b8e9546305092880a49a157c0aa5399dd575a23bddf2a68470d85a6b27cdf209451a6f9822a6269d}
\pessHexLine{bdaf8935b855096869a580574ae7f4ec79d2b029d72da4d2d5976fdee417b229a09443ba2c18a270c54c7521db4522a18942385e7256d6a2e1e75d71cb217be3f5951253a616b425787425eea4392b70d449036572da76868d6a4e9a1746c826d1dc0c656b8f346573c85466c419b41c1fd83f1bfe67f47d532fa8e6ec0e229971b12ab91693861944a3e4ada9c0bd209b488eb82cbcb7251fd337fc8ed77442}
\pessHexLine{f73fff49f7bffc416f912b77b852b24d887ea26146399fb66641a75f80dc71f7f6006fa1714cc3b5d7e5fe210823c59aa242ba4796e8559478bcfff5efe5d3a817ee047cc56acd930496c3c2297cc1a5a1d79a96debc017e7ae660d0c9298d16c8b686df257dfee20b5b6a7782d53e2caf5000a2992c0bcad6a1cb3ca30249b485644936ea35b28c8ad25d8d0ad6a4d9981374358958dd113557544ae86a5098}
\pessHexLine{ba421d3b5ad718d9151522adbb9151dc1ad329abd8973572e7c2dd3b3741ed5baf6e7bbfd2b93b7dc0c9e0645380636522870dbc47c0089131d459c7d3edd597072859f173b0e5878ead97d3b91cd840fc205509aced1fd2fd6f1fa237fe46b97ff4e0bd8b36a489a6ec5c7142de84375cb15abcb3eede92a1993095cbec3bae2432ebb4fb0c1997212da62d5d3b7bb28fba9015b2b11d4567ac2cb3a52137b6}
\pessHexLine{c2119bfbdfff72b2e5944f98d3a8bba28049a2ead5560004bda47484409e4b59c715947af41b1a0d968e6d9aeacfa3c86cc79479e3a31a8d6cf255c83a2357265c5a0d302bbd7d7e3458694e4b5e8892e3f5a747a7078301482f693848b69bc161fc3a832506ab9d75d27681eb8fc79467de85d03c2f227f9611ce6cacf2b145e490ff3834c076260c5f1d1ca9f7f972990934dde14482169b73991f66967108}
\pessHexLine{dc65f877521cefde06d358286d90469750fcf2392b10d2f7ff540632807347b87fffef06ed28a679e09f4b343c3b3e74466ddd4136fa2dcd5c1db700f16a52b468e8345668fbcb8ee82375c5d9ede3203d398513119a683f7a7a3242c175bc97a2750e561dd05f1ab64f326347af883c09ca1ca63fdbfb3f36f62009a0c2a3eb63bde0ca80d63563db67577a931e9f2e2d678d2519a49cb9f6e1e24e1558c2d0}
\pessHexLine{1f8f31ee3277160d26218024ea0cedda4ffe048d003d5a871e1eda7518e07e9b08768ff80427626310fc1a0241418a8e336d8df1a99e691b422c3121ced1d4e967a3a37ecbf4ad7bc2db7e845ddfd81976e01ee14446f39393b9b6ef8e915bcc6d4a635d333bad525c44c669ae0701c4e95abe52dd4d5ff185bd3cb7f1b7f74f7ce283ac0772f28d02b29742053df40e6cab9a5a52ad77f1a8316ed4ac29b48c}
\pessHexLine{4ed9da60316e6c3cf0d25f76657778b01723e5e134c1bdb571627997e3a441fe10cf25f0e30da1ccbe6326b7036788cd6968db8065c1fc40ecacd8d5489023544263059c65e7b69784ceec83b8d1b24381efcec490ce562c174e5604dba770469d32c42e8b6278e3ee2c7dbe5cef831e546f38fc2ced8269fd4577f5c1541cdb999b21a87edda1eb695ef2b0547b5c70565461f3cefd0ae9da64d895a5a2a253}
\pessHexLine{5af67d5377ea4edc5984d9f509065ac8052085edc8034945eb9a2fb80feb9b650f9ceb1b40dd26352a0b4770e809b418403d3854aec53b8cc1be1d2844d7b5a91e48b13dca16c0236d6ea7c0354405a901516a0b7a3ed697838e2d8b5c90eb2d5d6e6c3156b66d680f7c34fbc77b9b4c6b98eb9e8039f300715185069559a4fae645b4806d03dc069a7645dacf8f5d487a12d7ab80e5215d86103e627ab43eba}
\pessHexLine{2a867ddb4781dadd284f5d34d79ade4ce780bdb7f8c006637f2357a9fd00733dc176d1f02db32a3398b1a369ab471a76efc04cfb8a0815e0befa4a5f0330aee6cd044b4f1a3ec55f232b8161fb984fd726c9160707f95112e7205d03ca0e7f298d3bf870e08544190bce6491f5d9cae4fe78b3da30b0d0d9ffc7bedcff03504b030414000000080000002100e62930b5ec070000901600002c000000416e616c}
\pessHexLine{797369732f436f6e6372657465416c6c6f6361746f725072696d6172794d656d6f72792e6c65616eb5585f6f23b7117fdf4fc13e75d75eefc56e11042e1cc0491ca4402e31ec4302e42008d42e25f18e22d724d73aa5cddb2168fbd602411f031479683f47bf893e496786e44a2bc9cec548813b0bcb1d0e87bff9cdbf958bd658cf2e35572b275df5b1d1b5155e5c2a656aee8dbdb97c7e0b12990c829f4907}
\pessHexLine{8bb2e6aafaa3f66226ec4da76f84339dad85bbd2dd4258ee45963d3bf94df6a56da4e676c596c636cc5b3e9dca9a4d8d657e2e5823b4138ceb862d04779d150d6bad5ca0bce5fa35f37ca244955df17aceac59b23977cc68c16ad3c1c996b5f09f77de2cc04ccd9c87632bf60214837d33385731bf34272d772eab8d76de7635984e6a38f302ef8367e5515fc9f0c6eaa49e733b1305bb17240ed24ba114fef2}
\pessHexLine{0c90e15283a1c9862054b12f558336828c15cc81069099acd85c705817536185aec1ba2f84849bdb0cafbf6d938e9018024c31275438bd36ad14686f6bc5bd349d532b36e9a4f2785a959d3ccb345f08d7f25ab0ebabdbdb7dff5d07489f8b85b1ab2c33add0ec90936111ae24f5ecb28734ad7c6c9ccfb27b6e257a84fde98e9db3f5db1fbe43279f10e2003443a0c154ba3c5d6603b1d01efe26ac482d6d31}
\pessHexLine{911f19f2c31131047afb9eab4e3c0b8e00bd127c838eefdfefbaa1441665a8d102e0ae6718e92186455d532954e3024b808eda492fe1a2c99b5c39934de001746cdc817c24b5664aabaeab81ea0ece401f30f04123a6c4d0dc79d10238b7f87357b05c8b371e9ef7a0ad6e401a04ced9f344fdfc61a18b8c31253cc1886c38bf605f052ccdf453cd7282f76b60163a8a910d7870b1b56df5b5b1af71e3fa2f7f}
\pessHexLine{67a0817d2a35bb2b93ca976e549d81f8fac77fc7956ac15b766d4d534d9d2f7b15c76747776594da2cfceee86efde37fe05f86cc36562c108e7180ff978302863096e788e8e63215692b7757c97505bbc003f721c01bdba91a9ab5b4d2038a4fb56bc78098d5aaa8f5820118078f4de9efd73e171dbbfeeb4f706e7e1083a23a437b262b50e3208b432841127909b2e5967cf9624bdf0844cd42cc788c70082c}
\pessHexLine{25212387300dd147a1008106f91ed4f1dacb7b4141105fb90ed4bd817dcec71c2ef53d661b08b8df3a068659de97040c3cf8a3288386ccc8b53f71f25bd0291c141536b590e8b2e55c2a5caa3bebe04038b94fa3001d1d0c99b2119b00757d84d666d1e2ee9c43fcb63e05015b7fff0ff691310ac3f1733097e5c935f8e6670394fdf79f71db431ec440fc337b3962171f6284e583e09d769abdc23772caa261}
\pessHexLine{aff01e9a9d32a1a040be57942f47451903effdf2eef8fd186ca815dd7c7e8e7f817b1f125330e623fae0f774eba89b247b3180112a53089344afb035845b754aa26874148d6138140203b69fcf8af49ea2f3386d0d4fa725e9044647a1c464de426d6a924d69b948eb74f90f76f34cbc5eca350fba360f10ed7878936c0ec1d4e79cc32ffbd4135ff7a1b72dd6879ed40d92943a155c5f823479504b85eec77c}
\pessHexLine{818fc8e7e8089233d05944c7ce398418c49efa8a2e4bced5337b69677da646f1a16c4afc435107800e44c1fd8f68cd37e99c4c7b0caeeab418a87dd880a7686d36298cfb2d30faabf6178947d3aeadbc17cf28779c362239bba4c4480acaa8a0ec0f29d321a37dfea5a2f254021ebefa5e7181e03fa67795127ae6e74739949be30f8a77a619219140181d649c9c27c21d80edc52058cb4d3d2de5bcc4ab45c3}
\pessHexLine{c6a8b5fc82fb0adba5f1a25301e1edb232970ebabb55e8d738f6d8a11f956890b8871428a729a553f3dbb794d41303834008ba47ac31d04237581816589a14d622ccc52a6e0f530536ced88efbceead804f2a6a11690ab2c551dc003b48606506a780bfd389e35a5ce1ca4bc352a94a3602459af1998e6577168c192b3cb90befeff9f2892fa80d3df1fe58f6524e8078e4fcf7e19611e0d9d61ebf087e8e2c7}
\pessHexLine{99d5a7a707f2cd30ad0fccdfec0f3e08b5ab87f71d32c90389a4cf00f830c2d5d073bc5b0219a0b01326a4ec68a87f371a6ed24c13c648201c1048c2946b24ce261024d293738034311d708573c92a0e37387002e920a6302802d92b76850cad636342435768e27078eec7a84d00c16ec7a70709dc8c155f99ce3f99c0d87058e8761e6b4ae07df25245dddf3154897eed8ca612ec9838529393480119660172}
\pessHexLine{6747db82210b6140c46e035feea4d31402442661b903289e42c72195a2a2f5dffe9505778785c4973140d876be1c168e516fc666c6db6f277b4f24a91dfc480376ea8fef1f078a0df7a2a5b1314554cb784449ead03cad70160602c638c0dcfeadb066ace28cd7d7a4bb62143f345ccb7be32f695c0673a0afa34cb3b770839f7b92b957ba360d92352d7c2267d2bb10259f1964960fe37bfd7aeb93d127d70c}
\pessHexLine{c9996674fa80229a13c52702b2b632d8c4c3bcfb0626158525e3b5188ef8315ea828c512410220df41de8f5f664e264079182f20562c7d74c0ef12af0c48834cfaecb019498c2e31c10a4c020028c016edd3dd62021ae0890cdc0c292d22f69184c3f3651f49ebb73f4070b5e1b34b01d08b6f0078962f4cd329288b305ab4c568f3a1a021ff37841bbe044d6d7c9528b41d85905e1654dcf28979734b21dc10}
\pessHexLine{b1739a4ef25731d4db820a02418b67245d556cbe738f79c8e389efc12e5c3e5fbffda920bbe9e79be7a6d931bb28c23cd02b4b7dffa6c7ea31198bbba7c012cae7065984a3a84ea19ddae267357c3f4c0e2e169a9f4d0d07a0cc877e288afd94e14299d92a32bd31e54113b1ef72256e1b1d82a9e5b2f9f5803a1bf616943cf62e959a8a8ced353c6336ce329ce0dee503e5ff00504b03041400000008000000}
\pessHexLine{2100e3ca839f070d0000d22c000026000000416e616c797369732f436f6e6372657465416c6c6f6361746f7252414d536f72742e6c65616ebd5a4b8fdcc611bef357744e21b5dcd1ee263184911560e5084810db112c0391b0180cb864cf9059924d35c9d9a11ddf0203b90501821c7dc92139ea947b72d78fd02f4955f583cd21b99ab51c03c28ad35d5dd55d8fafaa1f595109d9b05f677523641647f9e237}
\pessHexLine{65c3b75cbe80e6cf782164e7790f4f7fe2fd4e265919c9eef456c88445712cdab2c9ca2ddb08c90a2eb79cd5c8292a13963535032a2e79721a2589e475cd6251750bef92e520899522e12c157952b38889922ba692c7c45b8f404e4e6fddc631340bb9f0be4c39cb7902b3645919e76dc26b5667db92dbc1bc7e98f372dba48a4d830304ac8e6d328e524bce139e788d00a1755b70c6a338c509b4b2ce769c01}
\pessHexLine{69be609725f0afda063ab69928a1b584cf22ca4a58065035a914ed36156de3a18446463b2eeb287fcce234925bd40ef061b7326b6086b75993c248a4ccca1dcca6419ed7a0479810a8cc83b967d806d324f631cff39af11d2fd96dcaf5c8a2ca79c1cb468dae410eb06ea22caf17dee943af8c0a5e5751ccd9f3672f5e2c3e11652c79c32f735c3e98f88bcbcf3c5101336de6e76954f3decea7ec192ae2751b}
\pessHexLine{81719b8e816663995d73b4535b660d83b15289867fa00ea1dd82a18dd0beb458d25406f45994675f71a0626d9544d011d1aab46a75bfe297818cbc1640412c160c565337b28d9b5672f6a58c369b2c464548ee313043045a5bb2777ffa1b5b3e6167d0a4d53c68031fcc7668875ff1384ba2eb9c3f7bed394ad26c3d2fe11b1655a09884f99b4ca28ff27d03cc3445d07f026fe0fceebb7f12dd82667282d4ea}
\pessHexLine{3364aa5d4d4775a8ef77dffd4b09025ddd309f7c8426ecc8d073d77d9ab9f9a5d8283bfd96f38abc4bf9660d8e244b96b412570b41c36a8838ae1c092335a7a8e47bb021466ce4c53088cb1d281f28c80b17eca99052dc720cb66bc3171c0c827787c1ccae3bedbe1814c4ba06f392a9705dd8f21439319f483e450a5a5370f7722df568a9204e40c811eb75156547b3061331abc67e62fde0777ffec7945c34}
\pessHexLine{0dcce8ba030635441be832efd895e51022c50a3a45c1b791e7a1c7582feafdf5331ed52daacc7ffb06e7d555fc4160bd7717e52d4effed1bf84148aad602bf1ae3643dd75d2433745df675cfeb1be5055f807f90499a5b61b04d6c149aa18101dac098a295e0eb04ba88862a44af4593ea211e0c41efc8f9a65140cd106265b64d1b9646f9068313a5c044451ba73d4f041e455c677b4f61233a20f9ed431d91}
\pessHexLine{e43d349ec096965257397aa28448b4ee436d970df3f768ca4f3151bc7d03e62d8ca197ccd7adecbf7fef09e07b109a45d4c0f28b90ed15e842d31fd919fd7cf24be6fb572bfc0e428ce1f3f01cc2322092f5c979c8ae563dd1d56a4c748344fbe592989193e5dc80c513bb04e8bda14edf075ac280f3c579a83f2e802d7d5e2c34e6809047e12312625d9e78ad95abccab444971e416c1e29c3dc1118b26bae1}
\pessHexLine{a007f84aa4a8a0c77a765626e0a808bb05dbf212301d70180de7aaec2b2e052a83c2e04a8b5851172663189aa5d81f430aa971e4c78f0f88c32c5d1d2ec838f8fd9674014b42253d28329c332c49e577b0c6441b28f2ffb254052a66b97a34129580af53c3b10fe390a510a66312d04fa85d577bc2eab101160cef4f445121fe6274a72ab9481df19954a5948ae0d0144f36ca2046a92af328c69cb81fa305b6}
\pessHexLine{f0226b1a18832041d999efd3a8adb1894012621b700dd381aa391227f4639a2556173f057eb725bbe19d4ed0943c085a2979609583a5159721ab390de280ae1b290a3df3a89f124e72581282da11402d60a8b2d3cf1594b277dffed5fcf754883ce8dd8bdadcef1e9e8d0392ad31e83b4209f0b5ae0ecf421bfd98bc91645f1b8c80aefd3409a203305a2e3b0b12196447cef68c1268494d0a39508de8ab6a2d}
\pessHexLine{4853339f86069a0ae52c97a46e0283903e296b9c5ca81fcdc08708b22ec2f3333b27c6785ef3bba4fa34e90056df4bed3e48aa0d7b9261706cd6560807dd0011340ef8ae66402b7a3aa3669a5a0030813b974f04546044f17b0852fc6529278001da07c8d039c830886ce2184e0b506841c1be478e344ed9de0aeae641e37dac2df30eb940f46be6832ae5fd4c984261fdfd9f7f6374961844e800eb205ca306}
\pessHexLine{d7ba1bcaec5b76f5eedbbfc044b54fae264676778d94ab434fb009e0febe706873c3ea8972be07d4ffb9c0fda0218204717e36dd319d25eee90c3de71fc40186ecee61f4c38123432b29593e97700e09e59d99097d8cc9b65475618d29a66ea8b253d920ab4569f6d3b8535474024aca0cf7b7375c963c5f782fdaeb4a0a185640991849d999d446bb7b4844b06fbd85bd23839d3ae60395e0fb9d76cd603f4a}
\pessHexLine{2985329c4a35832448871207752636dded7daeeb4d240b556702a6d7058a5ef6b5076d2bce09e4dd04f10b2741582846202e6047b354d59a295e828717b61b8aef1daf0f2a4b1843042928816af6758efb07458b75a699cbc7cebc8ca39bd874aacb1097a5e9d658331a0fea1d8344d17ee040d6c587c8c2aa742c0bd74d3b115c359a0a2cd5afcd92a8ddc9144daf3e7d0835c874c85ae510c5427d7b3ae7e9}
\pessHexLine{113ac910adca798a567d1b22f5eb670fecca43bd18dff7f56c6c854fac345e05a651313d6c35ec0fda2db4621d7cf27347ea23ed5b0d97500ad371ca1aaa2d4be094e0a0aba352f1441e367adef739d86d1ae75fec3d48bfc633c82ba03b9c24469f503e936d1460aa40f3089fe4467f241604bd094f5bf53136176136808c1b69d5503d64b64fc141004cd3ea0d564f4bfed67b9e436d94e688d00a1df66996}
\pessHexLine{81e3a0c459b43407c80b5b7929b7ecb914c962032a56227bc218f53ea2accb644499efa639a26e1caa789adb904acef022e5396433cc7ab2debc2c6ad8036b63587f884b0bf35d2877611e87325ecdfb7ec263d856d490cab11dbc68bd1598389c0c7a887f6390b2b96f1048c75532e35072c3c614d174f084c9e3e2ec817f4708c156f8e4a31f338ec2c1b63d1cd470df2bc68cd68e8bb203ea519ccdb9ae3f}
\pessHexLine{1bcfc1fb7dd59f0df060c235610a726755475eb972a2506f7f2d12e016bb5ef3d7c479d6d20374383779e54e720b18e7e6f093eaf349bc19b9dd9a566222796aac653f3db60f5c3d786dddf9c8555e9cdc6f9996de1d31daf4dd53c5f751334ec1c9fec1c947bdd94b88fb837329d2c7a04a028275ced7cae3178b43dfba2a563df439cdc3c2dcd6e97432dd0f5088f523e122dd2919b5795e25b35da40e9b9c}
\pessHexLine{9d5f1155eceb97ec953ec4fe86f91bf87c4978f92ad030fa4afd9cdd0ebe34304a45a00d2b6b257fd39674d0023b2bb4d886ed03fcdb0581daf8290c965028e27c36a15c5c60d932761cd01551c0f0ce7e7ee88671f6b820bdff6ef18ef381b4ebf78a0308b660477a9246abaff0141d6f63f0f01b54c6964b062a42e59c5c80e67c989f3e02085cb616ac8fe3db1df28589ceec68cde294d381f6d7b8bcc1e6}
\pessHexLine{b64f6b69bf7de5fb287690cc695308a5b6af6aaf8ae14df7651be788b1c53f7657eb6c67235339e185f48da7ee6d60676bb8a8ad2b658d7ac19eed0127f128f4b4a0eb557db88937a3d77d5668049414a2a6a34fba58e9e5d5b4611d141c1f1040b3d13380b8bb83672672a640f2205a4c9d628d3a2a53a65107d81c59c41cb199ceefb5dc3e3b6449f03d55d6a70bc3635c0e91a686e968403c2c8706d413ac}
\pessHexLine{d536d7d61a963c5f9c63dcf584291e5bf8b9b5653e63cbde98fde4061b7cb45ce49a0e43954e112092302c86db8314a1e1081f72e4da65be5f2e25252db72f48f459649a87f8573a556bb6bf5f0271d5686a2460e26af104a10ddb86b5813d1c55583484cb6a122e2bc049c3b03a6017e8db9de3d23b08fed0044fb089b73de63c438051f0194dad782160c6ad94bc6cd4c55425b21266a79ef148197560ff32}
\pessHexLine{c9b97abea36e81f0948e4b3ce18aa32a8af1c5093d4ec8737c79d2e885d1db128586a6aec0633cbca8fe146731bce6b92459fa87b9171e74f4f7c5f6d207a585e6b900299f5a7443e05eeb8c48ed3cf0e6067b17555ba7e434e655417f4372a1af92499d976c93ed79726a176f5fd32885a9ab78bae3a7db7a7de9eedcfb79c37b3d7cf751f2db91f2d43d9d3d7dd57c8aa8739f33d9f351143bba9e4596d060}
\pessHexLine{941838dfa30b785723340e167e169ed1add061656868672eba4762e71f7bf823b1c67c74214e2d272718228d50fcde5fcbb96c66aa3a2375bea003eb43809048108d6b5b67e51f1645d5d7f596cbf0c61c5b8f558ca304a3803b16ee58490b304a5bdf61a3b9bbfb1fc64a78c73f1131ce41a7fd3aeeeae61ed63bbcec9835e6c85c1323198da4b7408066f82ae2e0f488ec7ab432272dab1f44bc573bfd7cc3}
\pessHexLine{43338e664ea0f41491667059437863de7552fa3aade9555fdbe03b308d5550d7c682ef81d6bb4db35c0112cd194b5ac8b658147f2e7aa4e7fb2a2a6bfdf44f3dc81c54bca4a40dca3cc2dd0c53f5864417aa42e0a31282649cf0c970276ec6cc850e8d19500e941a29adeac36653738048f5c6af800092faf9e3e846e94ee4a43ca2d0821755d351616266d05700ceb56a2f0a8f9546d27c772e7b0d871330a8}
\pessHexLine{77963d71e82c705adc8c0f9bebda03b947f9ecdc34ec91233db99b7fddfa3f504b03041400000008000000210004bd483bd60800008122000027000000416e616c797369732f436f6e6372657465416c6c6f6361746f72526561636852414d2e6c65616eed5a4f6fdcc615bff3534c4f21b5126d2b7180aa71814dbc2b37b503411210a0824ccc92b3cba9c8196a86f4eeca35d04350b8d7023de7d243fb097a}
\pessHexLine{ef47d127e97b331c92cbdd9565c94253c009022f876fdedfdffbc3e7f0bc90aa244341b3a5e63afc4e8a58b1920db34cc6b494ea398b65c25eca99e73ddafb15199282d10ba2ab3ca76a49629ac555464b9690a99239295346121e975c0a7cad6359300da7b42473a618518cc6294b3c29881440ca8466442a9233aa2b055c52ae41e83224a3bc281b0619a36f804e644b94c015a18a091a92bd479ea039d305}
\pessHexLine{8d19391a9d9caceb7faa687cc1921fa5ba30649e071c0559a33b1ebe22bf13259b3105b4c91005b883a3946af68ae5a0983b3aaec431d3b25231d396e38be544f164b4607185e63bc2178c261917ecdb2a99b1b27f7a9a2aa6539925e448664b21734e334fb33292856192d30590aa72c268a9c9d3a78f1f3ff63c01bacbbca84a3ac918d1ccb8dbf30ac5df4024d04352b1dc042a0282b74372404e9705db79}
\pessHexLine{47fc85868797e064320c881fb32cc38321b9fecbdfc8f54f7f0fc8db09d84a329ef3125ec0d13b8fc03f3e17bc04e5e0cc105cfff51f9608b8604c91f6fd9fc9e2fafdfb85de2596f1a24b7660f82c7438057333e24f2b01d19ea540f5ecb768a87daa755a04414f10397846264b60c24552199381199931c114cdf81517337b61cecb14a8fe4404cf90335bd0b824b5fae6452c05ea06b7790a14462f5a1400}
\pessHexLine{2e9e9a87fffcbbbe055aa1079dedd6d205f127804c9e1741b04a8e262d49ba34629174497cf47598b33c42a9919c46f09b444014ac47cca40312964a6691929050beb0510037cf9bd0e1b38d4ac6f0fd5c87f06356a6c65ba0f44b38167065c24b6ddf43c2869a5fb11e850d4ac97326abf2f76c4904100fbeda014caaf23b13093c31b7620af9c34ba471a1c800d127f8b4ff7a62f0fd2d0a14f59b31bea979}
\pessHexLine{8dc13f90e77e231a68524cea5a3692d63f23ac0c462a5a8726385ac309297fa0e0d32a83d844f68f6949be22be791f190045135989c4b26985361c1bf16c5132a0f317cecd07356a7d317812ec2c9cb45a12c4af90da0a8c888f6f7415c778d8b1c944eec0d9539b2e0663c3785a65d9091cd0196b733e646f005fad6309a904e6c9666a438000b425f1acc727a249b2abeda5080fcecd05a31a4511cee89e82}
\pessHexLine{414b36e9908dcd719c5231636034da5028562809a54f43dad53019588f8d0751fdab6f7e84ff1a5e3267330abfb07b9803cbd55f7358b073d27109216a4eced0e7602086e3bc3eb6d9e75e40a8e08f0658161561a928e41fbbb441c35852ad654cc23008f532cf838e22ab48ef814d419542d463903d2f61539bb6df432f80267a84dd716bd2121f0ba55f3781e7786f4cb96a9a46a8a082206683f0856d8481}
\pessHexLine{e5047a78b7c8d381ad0a1b9a38480aa9caeb744e836e15ce380243e5ae0e9b67df58f5b27e1560b368bc02a56bb564fdd11a1f151fb0fe9ee5ca5a771717ae85c8bac1b0fff5939dd6b4c193fd0671361364b24481b7f6698dc93b7ad66af4788b46ae4fd5addd751f974fbd56848223146d8384c2b19be171bfb2d63d07056d6842fd625cd7a6be533d97d96b8dcd8d7737f536d9c3caa57b79f603fb035392}
\pessHexLine{5cda74f7a7162597e41b683b70733090106c8ba80663bd73e35607205d6466b86971f88ce45ce09dfa006eb60cf777babd2d704c729ae134e41b1dd6ef05aff751c1a75fefecbf163bfe6a838497c018e7dd766cb20aef92c537970ee8f8ba06faabda83df4b2eca30713d79deea695bb9f3f44926511078c9ba167819444616113042b2a05f3f9ccf1ea6db23cd21d27cb9bfd3330a13388cc1b2b58638c81b}
\pessHexLine{12db131c600bca1364d6204ba3c14dd7ef9a6de113628bbe0c88410f62c4a2c0861123b1e69e66eaa8f21f7902280171aeee9ce0b5e603202ca0e1800e09d467a1398e97a842e34f1467e4829c20dc6f6dc05b5db08228db098fcc2b5b626ab286dba5a53351b153c0d93af9f97d66a64694df2bbd60886da46604aecb80a5f98dcd7d2c67762c82ea8db24c15b73a05f55de7d0a03f301dfeaf47a4a47363bc}
\pessHexLine{7b787ee3b47278bff9c420f8e18793bc291cdbe6935b17de8faa47ebbdba9bed6dbbcee41c1fea7cbd34190bf5059aec4507894d55dd38177d8aa2b76d74725aa3a2c7f0d5ae6fa9e9f679e06a751a70ca9b814034dcafb68e5c4dc9bb61eafadc4cefd54c1f1ebc2bcd7a6d3075ccacab9f7e79a701f597825c6bc3fe271969af6c263729e0665a2bfbb6adfe6ac3d8bb79446daddaca2c4dda89784340dba1}
\pessHexLine{f8d1de1e199625ee85704d2a279aa937c0a0b32f35998c0b2cfc70355fdcb8d6426ae630f785f67469666bec191c8f00e7f03b0175ebede92e994b75b18b8bd558a64c3151eea97a580143589668b33bc5fea0582c5562a0d72c0adf117f043fdb5d26ee0a8d6e70e840dcae0c57286d45befef99fa3700ac0db356b3e8cd9db51586968b7f0841682e09272c19263a380c6181811e9bbeb9fffd556bb56bf08}
\pessHexLine{8dbabb92064c581fd22ec12e8c2b1d178c8c0e81d334088d4c98fb46bd2363a5ed2d609b9a661b3586301610c98ece67632839f08b0ccfc9d97316f30497b8a34b7cbe833d9b74af853e835bf54f70add11011788ab0313b7f034200adc68d7c9531f58576fbf93db37727758321a534c485d9a47b0d7d484ee1b49ccb7a93070f9ae68830c101a035188959bb3778c3bf2638012a6750c7376f47f811d1f500}
\pessHexLine{c498c35766c963b3791e8151e3d62be375aff82bc15d19126c978c29f4441f727ca6866a666bdb610fc110d0c39645a3001646af9333f5c0fda115adcdd683f5bf71084fcc1b619a97cd052033e4a129b0db366d9f6af78b5ee9e067bd83b48dce7cea1fd79b15ab6393c0cd66004a52c56ae5fa61be0d731c803fccbfde9ff47b6610f433103fc8cc2e636eeacbff69983aa3c82aec6ef2d4daa4e17fd46557}
\pessHexLine{a783b05fa4b7eccb40c68645e0cada8844abb9e3a693bb0eae0f16afcf13f1e6f5d247540b1c385dad30c3530f6937cc52370ea677ac2f569da6ba3c8c46a49d87b78df31b4b5433776eaa529fb3e117ff7db856cfee82b11beaf53df93653eba64abee1c3b2b34dd950cc3ff42584459e8904ffbbedff8ef15f504b03041400000008000000210000685c11720700006d18000031000000416e616c79736973}
\pessHexLine{2f436f6e6372657465416c6c6f6361746f72526561636865645472696553746167696e672e6c65616ed558cd6e1bc911bef3292ab7a148cfca342c23ca2a80246fb03fb661480602c4b007cd9922d9d14cf7a8bbc723721120873d781f20e7bde490bc969e2455dd33c37f995e03c906862cb1bbaabababefaf99ab228b57170ae443eb7d2c6975aa5061d9ee7b94e85d3e68d11e90d667fd6e6c69622c55eef}
\pessHexLine{ab47bf833733048b39a60e33c864eaa456c2cc41a4a9ae94b330d10624fd16a9ab440e78e78c80d29b7a3416eaa6578a79ae4506429101b4a991259d06c21831b743707a8a6e86066ae966407f9109699d5453c8e507845ccc75e56278f4554f8902bd6bf0fa9bebeb436ea04b54b0257775fe1276284b84ef94c3291ab2909d1b54a25db8aad4155a5d99146dbbf67a262cbec4429b797b8e31e803749e925c}
\pessHexLine{27f82d8a2c970a2faa8cae0aafe507ed82444f9117ba282b27c639c7d96bf72cba4497fc2714e28ed48d1ba3a0183f7d7a7c7cbcb17d85e9732c29744f6893317b047ca7da873217668ad641a9ad957c840f2919003d09027a3a25604b230b8f2a615420e9f45291e704aaf3525d02383485a40c8ae96e695e119c61df47c66b8f35b992ea52d2969ef4c22ee59d54943c48787b9895064336298020acad0a32}
\pessHexLine{cdeb52913969c19201f4906738a1a45116bfa723e8e04b64b77e54700af73ffde36ff0638d723aa3d09cc20bca9ab0180953d0c239fdafa011e8070d383deb41b0f83adc99b1a68b9a6270727cc4aebed27cadf1fc079c43e425af44cd02fdc1b3a3f58538473575b3c1498f2faa0d16c174f2d7e06d92b2bbc9982a25fb554e93af00119d423bcd5a7326dcfffc4f86ff05eda93e4463e9edb54214d3d8ca05}
\pessHexLine{6e889d7a83db01e5b359f2e4f747a9a0d2916e0e6af07844e1a24890d24c50ded45458bcb2553bcfd9604c4612a375e1adb1cfdea7e89570f1028d4e28fd927e6b8bba029b0ae16ad22f2951dcac69b7d286027e0a9f40e7c96e74fcc5f6bbbc0c407b57804a4d749e7d52c99ff6c2f7a710572b8b12b4cae7f0b6f564b8dbc89fa492761653ee496ea797543a32130eed3b6f49173815bdce912dc07aad88af}
\pessHexLine{f737be667c8d867ae4be0b46d7d49d0de1e18b907a2795b6b095c1c66057cdbd7aa6f963ad416499e1d6e5444961b65559e692eb9e2cd07a95bbf5aabca083ae9d9872b7fed2a2cca92b5daea6d7f36edac485b841c628ae3d54b1a6bc322293956d561bacfbfe6346870a95068d921a0c668d7d64fbbc4a1173dcb8fdf277fed4188bd2cd5fd1fc891ff33fda1b2faf17da44f4209a2c7ec551bf04ec6fb604}
\pessHexLine{de4c6c30c6a5f0ebc2b5acdfd5d0b7e5fbece873f29c0342ce3611a96db3a4bb256d0f81854cacc0f18550c08297b1893f2f94bcb0f0907ca0540d8b4940acd059955796305b74f2c93a98cb0d5f0f7bbbd70e081bbd309b4971071788c795a4fa0c2128e9b0113bb92b189771ed6f316a5b9a9d518911c211fb45912c219a548abd84b33f0287c433996cc50a6f0e46fd3e777738a38274826845f6c63bb894}
\pessHexLine{ea1c6ebad94a57e2b386070520b125a6c3b523869c9dec69423fa14f9949deb5e84694aef4b063ff93764cd7d676580e17c3cb210ebd23eb9d369d0935c5ed8af759c32e27248477c47269d66e94f21a40b61f1303565411e339981ade7aa0dffda151e669585439a925e1d7c4c1b32e622b5dc3a048679825dbdd03a2a675d0d8af57bb46bfa30abb594260132d53d84b12a2a62239399b9c0f1922a4f9e60e}
\pessHexLine{d38acb3f3694acd499e8badf06f1b63bdd7ffc3be377fff1e37ec0ac5785e6a0a1d7dbc34b06fbbbddc91eb2229533da8b256d76060ad6118e5dfc6c17efe088e38ade26f2a4d389fa87c901ec28620e7e7a76dcff144f5a9bf02bc39b1e19fa03123eab23dfe7e918e93546aea442298e9467f87242ccbde7f825c0cf34e5a7b934c4a9d48d8dc3032ff0776f837489bffb3758e0ea2b8cbe1bfead2fabb06c}
\pessHexLine{e522b5f2b667be6ce4af39a5ab1c637ab5507971fa2c87ffce4eef83bfd94edbe1c57bd705bd543abb35a7553b629856e2b64c69bc90efd77c5869e8b561dc920cc02bfc0b010151335fe0ed3b28d951b8ffe55f6d012b4c165e88ca3cc35466d80f07c6cdcefd2fff3e8c42b4c1b96a705d0ea19a870a45294c8e95e6d0c67f2b21a3308ad670b8edbac5a188f87adc8531595fec631aadc57862886b86fa0d}
\pessHexLine{dedc86a9de918edf06d0cc14b690e6883f84b4afc99d40efb3f805b9f3206b39346b3e9fc53c5e53fead9195bdf73e40b47d67e26d3371226d4fcfb4edfff788ce6155b29ff3ecd2cf75bd87f694c37a9805ba33dc28fcef358dc938fb3f61413b1bde0611dadbf7de3635791b2e1b4d0203ba85af61f49e3407034a818ea9371c6a63dddfbea550965ec56e8d679d01bda459a7fd4a482fa97f343a1afbaffe}
\pessHexLine{2ef85cd56f8d70afe283bc0fdb7afdf72376f0e9c9d1e8bd3a22a93523ef4764d8f82c64c27547742b383cbcfbfab63961966df7fb067668f05c79a144174dbc1ae52d12d89a58e781947cfca14b623af46227275cec62845d3a93992b14995db3b34910db2c58fbea4e2deb67303a7a706a3d397e90312e967cb1fd429404bad45bfb96aa79f586cc8a4b3ebf0f3eb1387d4282048419a4c536a1dc3bc2bbdb}
\pessHexLine{740d8759e3432320f4824d76f9f91ec27e128a2ae39f43bf78ff0f504b0304140000000800000021000b41f1f222040000e60900002d000000416e616c797369732f436f6e6372657465416c6c6f6361746f725265636f72646564426f756e64732e6c65616ead564d6fdb4610bdf3574c4f2565879684a47084f8603b095c206e8ca8400f8643acc8b1b8f07297dd5d4a568ade8200bd15057aecadbfccbfa4}
\pessHexLine{b34b2ef56139c8a10781d2eccecc9b376f86e255adb48553c9c4ca70939e2b996bb4782a84ca9955fa03e64a1758fc282dce5147d1d1b3ef609a3381604b04dd1d036fcf01ef316f2c57f27b0374c225d32ba8b052f460b22007cbb874be91611542adc44aaa8a33014bba0f4b5ed81298016e0d308d92a5f0ec289274d7d42c47b87a339d3e86f9b366f91d16bf287de7af4591aa51c2c56aa679f1266082ae}
\pessHexLine{8ab78ceb7345a51bbe699e5adde4b6d1d83a77568a599c3a20c17081ac105ce25953ccd106eb55c90c5efa425bf7d7280d9ef1eecba9982bcd6d59bd634bb8ea8b8e2249a51094c6b219716a307788da08e78219c389ebc8a0cd54edb156ec9e00683b43460c8d5f0c87c39d636ad96bac89c56377c6acd57cd658846bc79500ae35164dce29dd0de48cd8e276b5c9cc253528b5bcc2354cb86d849812cf6cbe}
\pessHexLine{69d5dbe2d8fded298920c4be446688dcc2e5e85b9252d7ef3642eee2281c798fcfdf77d27abf405d523fd2a0b5282269298d15d41a6bad72240ae53c1398f5b5c61226f0f0f9ef841e5bb7ce510803121efef877cd0c5d3e81d98aead04bb87ef8f2e723f1f906a7d484a6ce045fe00ddd15a40cd312e6fcbfe633b58cba23c909ef59debba52e94c35d23bb4bad66d2f447ceb459d2baead082ac1bc8cc4d95}
\pessHexLine{c998cdb4cbf25b57faef1033faf696e449e57ef9aba5232e6b325a65896876307a35fe281382057440f678b7dd0cca3a492fb843b52232dbabf113f71ae3b82893b45d0158b4abc54c1e3eff9338cabdbb0bf0723c18bff8c1db07f15ee5a5b8208872e2501f8cc6c960fc318ec7c7a3d6471e8d48f949dfb7922d30eca0c9ff00709f660ee297a3c15a330ed4a495d809fcc46c9a3363a9636955eb3591db4d}
\pessHexLine{f230287f40ecd230ea9a1b6b077b5f5a9fa307b823da47799f1e09d9679dd122a5d3bda24d03deb55f70f3ea2294a33598a77af201a9814a7a6deb5a2d219e5120a5ab4c3655e27fb59b7941191caeba3165e60a0166bb3e92550a37f0b4524149b182ebf6e07093b6c350cda1c777b3674c96e18d91b1a2d0c40c9a8dfd1077c66e54beb5f3491886ce3d756a7d4584b83e9fb9379bdc16275d42bdf09be22b}
\pessHexLine{3d0ab7c9921143046a443c6ff73c362531eaec7b37dbad56559b17a091b74a147b36a03f5515ce59d2ed9d0e5f00d0d4354dcdfee5b9870eaf86d1f0f96077a7b64942d4f6d5ef34347cdece4ea7a2e3414c711ca927ed8af135ee5e3b76010bcc79810176ec268014e6b7283d349f97d60bacbbe7bfb7953aa1b1ba262585a671f3ceb681c83feaf90a3dec5e082e2e79dcf4ebdb931300780455231c027a74}
\pessHexLine{357aabb099e19f3033286e21de98c42415a1820c7f853e04fd4da8204d096984b2709f6ffd33f41f504b030414000000080000002100370a951a00050000f20f00002e000000416e616c797369732f436f6e6372657465416c6c6f6361746f725265636f72646564496e74656765722e6c65616ebd57cd6edb4610bef329a637327618db450f35ea22b21dc36da344b50c04a8e1102b7224b2a676a9dda565c1}
\pessHexLine{30d04351b4d7023de7d243fb5a7e92ceee9212f567390e1a0b86a8dd99d9f9f9bed961362c84d4d0e22c9fa84c854782c71235b6f25cc44c0b79862c4ecf5a6d2fdb24f95666838c76bb058bf1f1e29ef7e2f9177086b19009e814419a133101fa4dfb720245ca142ada93a21ca4564654caa0b4280a4cbc8c6b1ca084b19057fd5c8c4378fec2e36c88ca78039d57ddeeb20be792c55798bc231d2be679a240}
\pessHexLine{0ea7939ecc92573718973a131cbe73b64f58268f0485a5b2e67257cb32d6a544a75cad92cda42591b37ae1145992671c0fcb64807a71f53c95a8529127f546c7c4dcc6a1901367f718b9c2c3ac7a68e5034a814e87afd9183a229f7031cc281d4b214ea3f03c4e7be47ea9592f475018db656bfc28674a65311543a18e4461e31bb21b724fea1e32ad60efab9d9d9d856d2ada31163a852f69d3f30a995d338d}
\pessHexLine{90609f8a68ea69a380db16ecc3f9a4c03bb838a142d113b42ee1e218e32c31cebc1a99dfb705899978fcb7ee84567007b73f408f96ef7ffdebce03faf33bf4cb992d80f602f00b64576631448a353ccd0812049afbdffe345ac1bc38ec1f9099fb0fff54fe1955a708c6cc762714a5a614d18341127d8d4ac67539bcfff0ef2c4042a090386c06199178a23e3dd4f62705ebb47aa2e489b1f3fb2f906edbc020}
\pessHexLine{85fb3ffe86b6498781a63ab4327eb34c1d2b19b86cb45da6aca9f9ca26067f4ec3e7ce5bf24b69b3bfbf0cc0b06b7738c9a4981bb7ac689867d7687d2a241652c44800e48323cc736584f76d2816ebc0c16f50b0cd321e3a27a6b80ff19ac0cf9fedbdef597a1d66da5aa9f57e74453c2b79d8cbf4921e1d7700bd091d49259302c60a726205892a5acb89ae1d23a13027d260527be562b651cd6ba48c6253d4}
\pessHexLine{7ca695828335319099866e95fcda1b00bc61b18658f0816cc981c38293f1ede249c9573fcdf91ae168cedd80ce0ccca1813bd5ab0f9a8783df9762d8a5306a98d9907cebf7f7a294d47f2d814c0841b04c8f19522a76fcef7831886fa4737b0eeb7e03b98bd958ac80fff5eeb398d19d90e909f0adddbd872152f2bee9ddb303688d15453e596e11530be934eb562dfad965342aea944e0f80689e8174bd7d26}
\pessHexLine{febd16e306fbdac814dd738941f0f45eb17d722313ad35782a1f47908e2007097d63cda4451579a6410d594ecb74fd3758fab286be73be41d2c798b1d4456afa7993f1646a91438fa6796edd78f8e025decb315cd03c40773b998cc01071d605fc3e31dc0e45e616b1e623fa1c7c0b2fddeac6400317e2e5c7117f58d57f9efbe69c11dd242c8968ac8882559da046ece7ec0323b878833fa181cfe583c96876}
\pessHexLine{891aa7fe9463f39de25165dcd83c4654ad0d38ac3a4aedc647f59369a1167b8a2bd5ba530d8882504bc6a942bd0988210e18157336ce61d29c4ee1b62ae31df88c9e68dea133a673979f9a21470b4d54625bbbdfecbdb7bcaea85ad5fd60b9f0f6c60a69d02c8b0a02958a830131ec2195c8e28307616e7256bf26bca351d9161918905bebaabbf6867073d5028ad7eaaeda5f99c62767d05f590f135b105e9b}
\pessHexLine{366a86434a11f51f1a195711c5f3e68758024bf50a554fb24f70cda66979bc9cc56b3d5cedd1d6326b166993ba6e34c5f91ba6439698b613b9af3e61ffa1d4d0a1054a325f590acccdba360fee4de0e989581d7df582416dbd7151d4efc2a1a4ce6e216a70bea1c8ce90e721b52dfa7fec3bee7f504b03041400000008000000210084a3e173cc0500008f1200002e000000416e616c797369732f436f6e6372}
\pessHexLine{657465416c6c6f6361746f725265636f726465644d6f64756c61722e6c65616ec5584b6fdb4610bef3574c6f6463334d7a69d3ba88e224485b3b116203011aa4c48a1c89db90bbd4ee528e6218e8a128da6b819e73c9a1fd5bfe259d7d501225d911e0b4f503a2b9b3f3fce6db1df3ba91cac040b06aaeb94e0fa5c8151a1c5495cc9991ea58166dc5d4b3d6a08af88ed20f51683c2959831fdef24cf109a7d5}
\pessHexLine{28babdff099c96089a4f041620c3c23e174d6b60c61467c280c25caa428321497a20093587513b1ea3d220c73092a68c1a96bf26154dc9346a60a2006e34340ac7fc8dfd689862864b01f46315695623783bf806f3d6aea5b07f3b12b4a0491bc2f0d1c9c9a6f7a7ca597a21d56b271645b241014fe623c58b479d2af856189ca07accb83a949411cd575f9f18d5e6a655648452d625d16b0a2264a0182814ac}
\pessHexLine{7bf104595171810fda628266fded69a95097b22aba85a1cdc431d652cdbd5e57a2073c3c0caa09a5db94f5113b83a1ace642d69c55b011ef2224af25b86ac3ef3bf2bc15cf51cb56e5a8a348901a0abb356c5451b2315f6a38ac98d63ca7fa6b34996c5c5e6af686225166848ccaf6f967f4b5b6fc1cf387d89812beb06b51a3f88c198402c701202e60381fc03d389d3778012f1f7361e80906afe0e543cc79}
\pessHexLine{619d7934b57f9f372466438f9f790b83e402cebf8711bdbefce5cf8b08e82b1ed25f5e6d03b49640dc207b6d5fa61634e913ae294373b8fcf50fbb2be98bc3bd035273f9eeafe09fddea378255b3374c656b2845f47046e9a48f694b786febcb777f2f0324b04a85f56a90d999eb871b877a7ca360fdae916ca9d748cf6f3f43b9e70283122e7f7f0fc7361d16c5fa81938957cb34749289cfc6b1cf9453d5af}
\pessHexLine{6cedd17624cffcb6587897c9396dacd0bd4dc0a6276e4504074bacac7f4e3cadf80c9d7396119424a86a2e268758559a3690d812deda1c92c5f41899a63e0d6e93f90318cd4933e55b49984239850a148c2ddb54846edd54dc80ae5945afb120c98a7a6468f7ddd75851236071bc888a14fa389c97bb682b1945800494caaadcd498e1b4a7b4dbe2f8aeab251c40bcdc627b396d427cd73b100ad62501883b59}
\pessHexLine{6e209762a2066a02f1b8159e8377c9e5c13710dff7d21f0cdd5b4e7ce85167b80fa978ac647d428176507541c77530fb1d91139d2eae0f8533362550b2222386ca9224d9ecb935f885befbb741e8b6d87e9ac2cba7f8035a9cbdba36397b2b7de67693c978bd77565191ec56e7f8cb3b9fe68c4e396ee6206eddb99b6ce03ffb10605b31b6a7d29a37b4c09aa69a6fd2da4277b9a8f2a282d94fbe8459b35ac3}
\pessHexLine{ab8c936f59921ac504d56c340759e384255b09c61d89ff17c5ac18dfe497331f1ac5b842276fadd8901505166e73dab8672b3c0d2205afb595ea2e1c36298bf339c8672444dbe94cd0aef3b7da2a8968e06d4a0b1353525c74141f9190f3d41a49efaca4b82bb693f9aacbf80a07ae1196f37e8bed2b09ec60c9352e6301a7dbd47a26bc4673b2506defad5677404356b8fdfef51615941217f9dd5d7928b6ce}
\pessHexLine{873439ad042e67a34f496fafe1a02548fe7b16ea877f1dd9f4a0dca79bbe92dd096603947d42595adc91523e5a7338e8b8ee88af68c5e4865de3b1e5c1b8c67c579a5c8213323b60ed035dccfdc4b375c8d2b29aa182331a059c94516190f21f744daf46f4a8f7223b5311ba184d100cf2ee120f2420cf98a079692c5598d1bc85ce6218c2ec1dd74d58cb2bfba261e13ca0f902e26987eb95c32f66f492eeb8}
\pessHexLine{14b9bf7ebe27d897f6623bfdfaee8f16ae07a1b4339b61568f38d2e4187bd347ae0a949c2013fae560b3617c3e69f0681bdf3ab38e055debd0b5e9ba2d99eba9992d3b6d8b37885eb5e285cdf3941248ce6f9cd0b35ecb6ce9a99e4092fa6af8deded2c5336293fef440a8ee282e8c10374dbb33be4bde61cb28b02cbfcf48b23d8c5b3d9698599658d244e89d3585b450685e3734ed574b32293d1d2f88e229}
\pessHexLine{3329b50eddff32ff31368baeebf224edbf4142b642dd32f71d6fbf1cbac56dc5ebaf77ae5c5d203f1b7ea40a5d95f03081aecc033db4ae8bad1c913e2fe1fd32315184742ad0efaeff3df907504b030414000000080000002100108db5a2ab030000e709000033000000416e616c797369732f436f6e6372657465416c6c6f6361746f725265636f726465644d6f64756c617252617465732e6c65616ead564d}
\pessHexLine{6fdb4610bdf3574c4f251587968506a88de6602b095c20491dab40811a0eb122c7e2c2cb5d723f641345811c8222bd16e8b1b700fd5ffa259d2545518aacc40d6cc030b9b33bf3e6cddb47f3a254dac2b164a236dcc46325538d168f855029b34a9f63aa7486d92b9539c174c0ef7be04439999920d87ffc0d4c5226106c8ea09751307c26e98f76f25b0385ca50d0db8dd2d7c06406b4874ba6eb66c5942cc5}
\pessHexLine{80d92681d27c4621e1cf38e10ce06da9244a1bc3e3fd40b2029bed70f67c32d906f7b366e93566bfacb206aa4409a7f554f3ecf92da6ce7225e147697186fa05e37aaca861c3d7972756bbd43a4d455889ba63a6c9b4dc4205b2638d92750ba7c832c1259eb86c86b65b3dcb99c15758285db7c79fa13478c2970fc76246eddabc78c96ee04c895aaa8253ebcb8abe8b365f1048ea94903acba6c4b4c1d4036e}
\pessHexLine{738e053386d3040283365165d34ac16e0992b65364d6c0e8c97038fc244c737c86a5cde17b1f63d66a3e7516e1c25329806b8d994b3995bb84941199dcd670e5849810cf6c8677e235764c1dc796176bf120a0c12a8dc54a1d49d19e4868fc9949984d34a3d2bf493882c5fbbf7f87b06a9f22b8788dbfa256505d42c868f105912761f1c75f14fe18419897b458fd307a2ba300e827cce93dd49baa860a18e4}
\pessHexLine{65149f7243e8eb088edacde1ce9dce508f904731e98bd160b356f7e668f1fe9f08167f7e6c12508ac3d180d21c0c47df0d4a8d57fc768d983be98a629c532c6c77bf4439a32154d1916fb7c9fee860140d96e9a940d52cbe0dc3c3e6617ff484e03f85694d5b04696deedf5831e57449b6b2d29e9ccd118a46849e9a0768996a945aa548b293b3310a6160fe283c3c18ac7432f73d341d7970af998d53666c22}
\pessHexLine{302e4add8f6753074b2084a043ed0b31928697ac877e57e19e370fb197eafcceca1b196835e9f7afaa4ec94328ea2bf6d12d121e76e6831d636eaa6dd95cdcf1b6c25741d85e9498dc6c6deed54f127d23073d4355ab1e3256965a3f81c433b4e37c732f37cfef12e439321193557b5675a96edada21556a0d764e387dded299bc2d4996dfea9256a5f01f0432435052d470d106f6d625b0d74d66af8175f979}
\pessHexLine{5fb97e285be9bc62d7b5696cda7f0c7b657cc110bf4a0cfda577f24a890c3ec1438166a2d071a0c8cd5b26ba8b9540f219ce5295a3f61ef2307c2d3ebc83bcb5db7b38f2de8abc2fb8d3d2c063ea94cfe9536a4d7f27a1fbeebe714c5a579c3b194fb9dd227e975992be3ffcfb7f81345f64d27e669e0ebf6e44558b76634a4872a2dffbfe9bf31f504b0304140000000800000021005e46abdbf6070000ee15}
\pessHexLine{000027000000416e616c797369732f436f6e6372657465416c6c6f6361746f7252657461696e65642e6c65616ec558cd6e1bc911becf53746ea4488d2d62771108eb00329d209bd886200908b0864c34394db2a199e951778ff8e304c8610f4eee418e0b2cf6903cc7be899e64bfea9f198e4859c66291089034ecaeaeaaaefaeaab1acaa252dab2b392e71b234d3a56e54c0b2bcef25ccdb855fa8a57e21222}
\pessHexLine{897c52524bf1b4d42b519acf107b23b8a9b5c89e961cabbab4429b247976fc1b76298b3ab7bc14aa368c4366c5cb996073a5995d0ab6523a3b9ef2d98dc8d84c692d6656aa128f5ec79041359725ec5adc069f16d886a232631939ce0c9cc1598ba8306e9d4e3eb335cf991139b4612f934e29870293b2e36749c90b612a0e37ce7f7f79b97f838b685355a264dfc09385d07f81a7675a943c2e5cd4e58530aa}
\pessHexLine{d63361e2da1f05cf721c7d59670b61e3eaf9921bf146144a6f3a2a634c2f674b91d539dc9177ca9ecda0d0b071138db0708e2bea9752db65c6374952c26b5554b5e5539c345e3431c24e54e56258f035dcd1762ab835ece4abe7f879b07f2166af446597ecb7b4c72d623cadad60ef28103993f020ab671206aed98c2362d26e58a545a515b924cbc558e4b961f33acf2f1138be10e72adf94aa903c4f924acb}
\pessHexLine{3b0e759998334a1f85d05ca815eb69fc396578ece3dffd77ff62a72f5a0986dd14670bae37a91d74d771515566d84992a8d6fbf0a1628557f637d6bbc2d31505c6302cef18e95da5d06252ab5e4b63d38257ac37af4bb6662f7ed7f5719d8efafdd4d4459200544a8bc2ed4f66646d8290770c2efd53ff90e9d6c72b76ff8f1f1b483b29b6c42a1c9b6e12c696fc4ed02d0deb492b0a83c3e426ebfd4196d0f6}
\pessHexLine{d3bf5dc8a013b2f4e3a53eeb16cef2417983c489cc4778490706f148748b315902070e35deaf95b44bb7f15756cadc69012f84951955e89aad0d934b6c055f4980a932dfb07731f413921cba4f30e73e5d07695e55907ccb6dcab30cd19ee01f9b4061d8afcbb9cab3ee5d772e12a45421161ccf620d4ef081ede43fe994632cde730fbdfd9a064ba19264d9003b024396c682db269e547aab26711e1299ab31}
\pessHexLine{359f37205937126fb8b989096d91de0b1a1954b5a7d7a69f9e84443eb63f6ab2d6e60cd616a2149ae7728b9a75b221834dfef43c4f1e4b9e83a529604f68528f9d1e740c4efaed361c12680bb4eb9e262b7711ef5c0fe9fdb3d890b76bba029d3ebdffeec7fe818b04cdfeb2c903e404e9616be3c623c667fa17a6f3d9f131bb42e3106babb96f4948e40d856ab6e47ad1b62bbb522e4b063164dc05cbeada75}
\pessHexLine{19c02a994b28e46c2ed758a0be272b543844695d69b990e89a6d3fdab0692d81626fc4b5a68828689b80ab6bd488f7600f54fa09309d9c1c753997789b6b41cfd0a57d80075f383c9d7c7974707fd4a5a640ca21cb3b90c7011415b29c1ab915ec390ec7330d6107260c00a7de25111ccd7a3762631c341cbc53515476d300fd49b9d10e4de9157b170eec6083f0c303801a0f865ba115b1ca35ab8dcb747b8e}
\pessHexLine{5acd617349078dbbf11db6e18b8f643de03222ac9d49dcf08211a77090c0808094ab82b437e3124c10ee083bed6894b4a3d154a15c6233696129ee04821d8620e068e8a625d252f9398b46a604eadc45690f0f02cc498c21d66e944a9db7d4a51b88139190309d86e33405ba892ac14de14a8db319f2e0cac4d0fd8920e71aa3563bf67520ee42307125f3a18c8df4c34ac8c5d2ee621d8bb9049062abe59ada}
\pessHexLine{ee19fe962c487b1eeae582f484b5149f160810a108a3ce6bec952896a974caa35003d98e9857d784f694390748e4c0f053c68acb31f15195be6070315d996651358baa5d1cd35a1c3d5f359480be78e3ea09877a9a67b276a5e52fd3774a3204c60dd1f4a1e2c660528d5a45b4b494d40e37cdc69636447a123895962a5adad2527ac7f3b8fc8df32b2d1426d2dabc1524f160cf954277871a06f632a02aa3c9}
\pessHexLine{a602167be3749e737b9ef332f51bf0825c18f5f16fd41cc504eb6ad871a1bf7905dd23f2ea500cc6e9cab91d34203583475f425237aea105837bad89dafb83762683f5c117473d72d04116443b1828131ad02e8a9a09b8dce9b156aba075cce87e1545023a137fb7c9e1683a668c95bc0b84472e401350ce37aab67b5789dadcfb5118a3db21b5095bf0c953b2f29d7acf28bd57a611f6810977e2d14ea8aa38}
\pessHexLine{78debd4ba680dfc48950a5524dba9a6b5ee4e270872ba1dd62da9838856d54c0d698d64ed9ff22a96150745cf4da07d8f14bd352c2a0b923e096b39d36b032436586e3a1186e87d5706d86b07e4d2fa34d825d6e5cd4effff943b23b9906f58f47d2dd67bf9114e1d591118f3bc2cfe58d5849349525141adf3596ca88f2d07b353179426f6da06a4b4da3d346fca4dc6d4543607d96d719b5cad552d08b009b}
\pessHexLine{73999b0ea747b71a5abf651deef6a9eacc31cb5b7c7ecebe66b78176e79ea16fb1347a1f13d7147f20f907ebae3e236f9b2a97849f16fb2f18da2c9d090b38d92a1c1d4ddddbfa4bb25bf6a3121a77c990f361ff5cfffd881cfcf2aba3d1fbf208521d25ef474d0fa1f671fff1ef6c7dfff1a3777ac8d65fdfc2f0965e815d1b86abfd5fd66f0e73385bd1f2255d217eb790baa96e9f4d5b4d7aff0cd60e1e72}
\pessHexLine{fc4c36e15b85417cb3d320d85bf12d462bd60b9c471aaa3ee9befffe3ff44207544d4a31d93a210c0c0ed950a9d3b07afffd7f3fa5efddf5a7f5a1e865261e5178b8d99c1cbae3afdc643edd422a9843b43b8de3d78ae4ffb7d93cda2ce2b75fa91b127dc7f07640098e04a8d47d31fb6aa462da7e4e23798c55bb267d6a309a36bcbecbead57045443e7cf05ddd9f1412966607f8dd537be069017ec5ef535f}
\pessHexLine{30fe0c504b0304140000000800000021003eb5e84108050000ae0d000029000000416e616c797369732f436f6e6372657465416c6c6f6361746f725375626d697373696f6e2e6c65616eb557516fdb36107ed7afb8bdc9a9a3c45e5ab4d9b22149536440d364c9800e0b5a8196ce16518994482a89330c18b061e85e07ec71e84b816dc0def7de9fe25fb22329d94eec6459b719494493bce37d77f77d547851}
\pessHexLine{4a65605bb07cacb98e76a548141adcce73993023d5312652a5981ec8b4ce993a660675c0bdd567c2e008d573a9b4d9651a83606df50338547cc4c9df2a17656d605433c568236a90024c86a05981a01abf90714dc7705a3619339030a5c681dd66c84c7314069848a14445f119fbf55caa57ba640942923135421dc1ea5a20c8ab9f3dda3b395904f28562c92b4c9fb7c641204b14b03f1e289eee5d60521b4e}
\pessHexLine{0136989e30ae7625c1d47c7efac4a83a31b5a2431845d424c57b9a6523dd5628583bb18f2ccdb9c09d3a1de13469471925ec000b49689df963141a777833d8ce47941493154fd9391cc97c2c64c1590ecd891685f71704829052a4b561839c928b890dd8fbdccd99d63c6179a0d1c4b274500a76412129334066343c58b79f6beb54f4c7589a0c1eda355b0da9b098d62ce61e436c2b1133132bea0af85ac026}
\pessHexLine{4cbefff91b08198d9e101401931f7eb2731d08b392268d340482ddeb7ddc7f293ab019007dc2d66f931a6090959dc86194b548dd26dad6bfff60250ce70a74c0b8880c2f7096a008cfe800b169cfa43fbf7456fa2fc3b0ffb0e7bf88b51e21ead0c95b3018936342a2246434cad819bad6b26bd74372d56ae2a20322b7cf5ab1b2ccc7ce2c72fdda3a1ad8c0ada767cc44459dc739c6fe3134b0012d8a439512}
\pessHexLine{55d4f8f00c55467d12393b62853b6aea9f8c9d7708079b5b774c01011fb80ed9e154e6b98c58b7effe845a0c659ec2edbe5ceaf18225262e641a274c1b087526cf6163e52608b2997018eec5931fdfc63054b268cb6833c2d2d466c43e482d32d3e42beef82cc65811d4716301a04970483d2813a7169cb5ebba01a5d40fbef40f29b0190ce9986e7b146d7bf111282e460e7d59ebcc61091a7010ce95480e63}
\pessHexLine{a294c0912f56785de5a274cc529ec428ce30279a0135b203653d36a684e42a147f78705d29bcc7e35a50234e69d6b24bd78382137f8993efcdad9c1467cff6e1328e79f6f55d57ac7d085429d88b646d484ba2829403c221452661eb1398bcfe0e2ebb20b7b424f1bea4efbfc2aecc73eec26370d9b153dee1e4f5b776efbb3fae6c70e14edd9fa32b7be8dd75b6d667f67b33e6ffb79c6f0fb0f1655d08f7a2}
\pessHexLine{5ab31142d689a807f8195aa650129ad33eafe9daaa0b2a4e34e066e1b8a93bb8e2c9a9f031f1406fadbb2c85f3ab742351fc98fa5b55bb006ddea79d1e868ffa2b04da874ef9cff313babcc87c39de7bbdfe72b853857372e4aedc795d9b4ab8af47236d8dc85c4f7782caf0216f6529ea457a5c1453cda46624d70b344191c646124dd2b6d9d2298fe98bc2216502266f7efb34eed2cfed978bf540bb266f7e}
\pessHexLine{f7eaa5cee1d482225a7b06531451ef96b5be5bbd26f7fb77d1facaf781b3f2fe28e6fda8d7dd8ffa4ba34ef595b021b3514fd95df81bfc0676577ed481d367f81552acd58b45cabf6d295fdd4af5e65d01aa19d9ed9ec2ee296dfa2f9ea218d12d5ffd4b2198bd9434a59f11bfba491bfecee6fde4220c17fc2ed38a624e2bc2ca3d89428f3cfefefdbb6a854bd49dd42264c5c0bdca169dff49374836087d6f}
\pessHexLine{bdbfb1e26b3bf7d2b854453a0ba9705ab22c1d57b5a4e1fb42a2e7f85efd33c6b794b8c2f86a29e7176c7c83dc240377d97eb3322c5827324365cb5835ccbe5512e660cd4942352f0a942cfb7bd77f59fe02504b030414000000080000002100cac134d084130000b952000027000000416e616c797369732f436f6e6372657465416c6c6f6361746f7254617065536f72742e6c65616edd3c4d8fe3c87577fd}
\pessHexLine{8aca2188d8c3e14ccb8e0fed9593f666065e782619cc2ce043a34db0a952abba295243522dc94e801c0c63720b020439eec5809d5fe0bbf34ffa97e47d5415ab484a62cff6ce0c8cfd6889aa7af5ead5fb7e8fa596aba2acc5799e64bb4a55d1d7459e96b296e75956a4495d9423756cc4dbf3d7ef608419f80b55c143952659f44d5ecb6b59be5de76f6555accb5456dfca72a900d4fed108ebb55c16e56e34}
\pessHexLine{7af6f46fc45b59272a17f5428a99cc2b296a0de2ef2a5121885bb9ab4492cfc432a96ee15325e66a2b674f376a562fc4a628675534fa16a65775729549b194e5b5e4a9f023cc287201830064b91365b111c96c56caaa92554860558d10116718254b094ff299dc8a3a594951cab92c2b51178460952ca55825e92d0c2a654a4b8ba7cf46393cafe0b9146f5ebc7bd72521d1af58c95c747e129a2cbf0260e7a5}
\pessHexLine{cc13d14355f146dd15f5790a1fabd1280718c572b5e6ed5632ad55918f46ab52dd253552714e38be06728933417fee7fff5fe2fe77ff3d12e25fc5c5a598fe4c3ca7cf57676757157e9d9cd82957d593aba82efe39a97d98ebdc810ac00c50fa8b8f09e2f350c408f0e292bee64f4e433a387c369ec954cda418e383bf9d4c4f83e0eccc019bf32fcf2641b33290bd28e59276145f156b38301aa47716c05f3b}
\pessHexLine{9f9e7f2526bfc60f5126f36b6090b3a9b8da012e70a86ba2140fdba87ac118aa0c7163d4e8495ae495b8023a08b5809fe09910e5465c9875c257c0d41a7c8c83c355b189ab759a5ed2d83401de02005ffdf467a202390006cc76e2e2e74591315de379925532741ed4e55a5ed2846229af93eef6994a31feafb37f8782eec6c7ded3404c79e303e951ceb383c4e8d2c050a74187c9b148ee508eaa1a501df7f2}
\pessHexLine{59f06c32751e5b14fb88a91f33992cf8854c6600def0d79e6588e5a6570cbf1f326e0d710d1162a81697a8a49e0a542f2076392c5aab3b9407107e389f196aa7907403519109c27a051f6a5d81bf8d8a345daf76c00c9294969049ba20ed81c2f5b6d8bc444534ce59b8023196f0e9455e973b3ce33765b102bc01c7f1f3fbfff8838c4ec5fd873f0af8cb7b23b647b03f472879a07f9d18668039a2f9b9cb5f}
\pessHexLine{fa24093107072343faeb1c679f895e9880255150ffe8e38324c7c9515d26791567b5009ca30c187f53c4243d329bfbea063435eac44afc56a3f36f1e490c2e8670b990f0f0069ebc046bf223a4194ea7a591dbe7e226ba4bb2e973dc722eeebffb93a55d48989d4693fbeffe17864a90cd66fca933de503374a995bb6426482e1c98673911c68563478fc1f7c0100498162982a4c82451a454d78b5a8c815199}
\pessHexLine{ab030d3c40e8a3bba454a4fe1dea80fdab9142efe86f8e2c04b45212c9745e96c94ed3ae6d2a765901d263087affe1df85d264d4f3a34afd46862ea9f9f985ba34a78ea3c7eef0133802340cf610c47c9d0360522199ac91326578039b61dec881c36700e5c5fbb5ba8baadd7229148cb45c60962c2f35a665206e5838df2cc071010f0394eca654ccd4a0141b195539184bb2e7c6a7d0c61b84319556062bd4}
\pessHexLine{24e3b22896b07d22669481b03ff1b7456c9f26708eaade019569fb1f4d3ce44d5e6ab5ae1682161f9b2331c787c05ba756827a22d27e5a7cc77d830fc91d9e34d27586a74c04662e355b23ec1119a4038e8b70679a97a35c6ebe965976882cb8158f7700c7f0260802e68db7080df9019cd06b74f250615b6f52147391887ab702fc1cbeb01c81b890cc7c1964d6ca4fdb81b1e5813d2485259f07a8c44242c6}
\pessHexLine{7113864c3da5a983864e682850dc58139c13cb2f88706cdbed69eedfcad40167fd10723192faa592d9acc5eb03a87303403b6a4c1935a6408d390e8fe32f1ad021ca45484a9d842306a908b52c848dba8c93d52adbf1ffd1f16a41a28d877a13f87bba48f26bf4951a948c413cbbffdd1f02c78f73b06e4cddb8f7d720f04838628fcaf15e43086fb4d35bcc63f6a92c290081d3cb868d489b57b1dc2669fda9}
\pessHexLine{1533cf3ea4b18288f1830d334efcb58d159c2dfad21dedfd4bf9c56815386ead5306ab147f3ff3b2f88dccb57c7cda3df1d28ed7c3e04aca2aa0d93976888821a1c490e8bb06f231c60e930b64ebbeaf0103781a23b688f07304214bfdea85b09bc3c55a8e01e530bec9df9ebffed427617caa47380a935ba1b3d0b2d897978a5ecba45a63ca668cf12811c93fada0391934fc4744c0b01373f23e19301bb51b}
\pessHexLine{b342b1074b722dc6ecffde34c90631469414ed183fc1a1f33e22e088b7a49d3d347b0efa570a35f15fcb398b3d8728feef7f28d1648fb25c5344e1f0fad0b32225b7cef1b4d632c44f29c462754fc2c9d23796efffca44e993498370b874f0fca94ef160d2f4eb02a401c50741e097471023eb6db15fb1576263e211118b984389af8be52a29fd48a20276298bf5f582620cbb05de9348289f8bc106fcb22e29}
\pessHexLine{c93dd2596a936bce90e58bb99f98b601088dfad4aecf7031346c7a34b41bce06998c3d77c913473e92382546f81cfee0980f64afd89d46cb64c56ed4c148230835931f0338417fba5f12ae76e8421ae4eb824ecdf0361f4f4261f7516c6c88039ecad941d9a1ed11dce9be9585a01084982892db3abe96f58b4c2ee9a7bffcb949b5c26705200a90e505fc5b6b8a38710b81d0d3635839f41e180c2ff5c4592b}
\pessHexLine{e231cf39a56b0252fb94f2dbeb7c5e806ea343d0b18aabf74dfc72fffbff04da5c0ed019963e7c3a87cd790f6f7f1eb67e2caeb6ba7b3c9c65013c6b94b4c8afcbf3f21a73ddb3688e22de11fa7d0b37597ade0ad5ee164945d976ad56c5bc2829e9de687027dde39f858971bfc8c3d0c84d3da056fe480a988b43979743ef48f40e21d8ee2f4ba24fa572a2eaf96ca6b04e04f45aaeadf1e2726a0ac10d0485}
\pessHexLine{b95bec206f57e5770808cb4b9b85cae4c8b38f8d61bc2a4ab07c9263a21dfc80696ad8fb4e20b523400cbc332a42d52597ab46602c11182775cdd9a2190db9f4fbac5a65aa1694585700b66aca3154d87d4a8b8cd262b5a3aa171580b9d0cad6b8aa1528c28449219b6c206eec6551d4609af24f6e7fc4b765329fabf4639ce0c3bea231b93a595b27d79cad5dc2f05225193297759929f188c51017e7c989fb}
\pessHexLine{9552fa06dd20026b20d103020875eb19af154d0630e1cb124bef3ae1c28c83274785fa52ae80070005e2b70ab90b7851a10e1609f34e92d7a3e53aabd50ab99719885539aaff943c3b5501b35234400b24c00cb94c4acb62e92201eef2940549d2dcb0444c8b7e9e3c95c79afb135645798bcb6b2d3d797ef220453d79f213efa49ffcc4f3370684147aaf03c28a413cebc61a3f8c48905fc44c01807d135561}
\pessHexLine{2fc27013a58121c31d006522ceef8578d0e4776d880bf6e261872d929a77fe2060c3e2b358c3076218ba90f00061f6fb565a7d3c4626c5db91866ba503423e400df169dc3f4034a49d5f3abf11de19651fad82d4d679dab6cd9e5fb1df0fb759f9c752b22c71bdba1ca30b67d37ab3ce504371ac77b74a0a7a65bd48f8ad4342a2d0c948b45b59d08492c2a694e96f97c2a95c1391c4b2ad1a1b75b26ce75a81}
\pessHexLine{3c8a6a5b6315a9ea55dd14d23950a1af4047dd67800fa9c9408c1df84df99dc974b404cfe0640c3641ff1a4541d02ec92fedc6d849714bf236c6b745f931ef4ffbb0bf9472c5bd66c0f26088c9934547d6b85cec2201211536862519e8910a45a0f1c0463afd50ca6bb08711b9c55ed5d3e4a115f83d60d45c170738fa5fbc9c03ed80cd58939ea0f3ea9c5549acdb778cdc8241909c32378b319f6f0b364876}
\pessHexLine{c32a0cd78e40bbd72a35168f8eb25f00f0c134d980865c9e376a649aa00794bf377111e3e69705900e371f41871bb0ff2ae032edd4a30f3df2d35cd6de601d810abb8c8aa9283e0a2e4d18d64d8521d722076abe365e15f1775ac82d7adeb028056c181e704fa70dd528a1097ede5c6d1bff4f039fa3275171d8a0e1a220faae9a42ff2fc965b1ae8efb68ded71fc0613b9e3d43ad430a3430a6a1a92f69fd31}
\pessHexLine{ed8f155b3303aaea92aab140bc8e0c6660834d037f6c7bf06cbf1f69510d2c742d9ac9aa30af217503070fae6c5377071de3d425fc8f4f7c5a7ff8a31eda5f5ded0e3779239ab492c92d753a6e4d5b0d3e18ef5d2ff0e366366e962a6ee91d1557789c0a36542d30a1f4973fdb4e45f8e8ffe6fd4a5fd8fc6ee3a4aa8a34c44ff2bd638468ecd1c862184f07e6c4482f8853afadd233d928a05e99e9f1d4ab4e}
\pessHexLine{18b8e6913aaccf4c2ac165d0031ad64b592fb5b961cf3d59995ac9713d6d6b26bc3a7fe75e513c19440da9d6722c5bb68152654eab9b27b508edd12d002d02ee902667b75c8c44d073d85a844d7b6db5beaa6ae337688e302ee870eb66c19365f94a2cdba9d7e20818a17c0de2193374efc8c3e286aeb4b8c30cdfa2a9a1700397718920ba5cfae5186461ebe290c1795cefa687fbf0d00d7b0fe362986445ed}
\pessHexLine{00a1ccdb07582331b60de7b955cac7d9151d0851eb003a8edfd12e04ec2d03e82280b840e0a1d9f4e5684f49c051ccde84f021e5014606850270b162b9c7fb841d803cdd8420f8b87822d695caaf011f6eecb5666e1867776b5966078f7d668fad552d070c644a5ae60047b4940d53d130ef01c9e8f44ebda404d267e9ccec50f7a32bf38e9519d6f1891c4b2de7d8303d2085665f543285794ade1204dd17ea}
\pessHexLine{b684d273d3f4495f6c5b679b7f5b47f0191a24f644d17eeb0f2f01f25e26c38e65b0e41d8f0e1e248447727acd66792f2c9e3f2cdfd9865957d406339a980e6ab6dda317c8739bf734db0e607a13677f4fe2ba7bb9d1bb39dae66bd2db87cf81ad06ec80d723dfeff6237cbf5b9083b8dbe7eb9c57d8f4fdceb9ebd7af92c2ee8a758d5a5755f446d30c9e90f7648370b1004cd1f6b13fe544db2327962727c1}
\pessHexLine{0db0b35d24be01aaf8bdf66c702aaf1ddfb4c350d1908b96b0e7345bf3aacae985e1c55e9828f7e35487969aef13fe1b7fcfd1ccc4b14b7c8d75b806d4918509008f670408bee6710ae2d332a9d3854d2ef7b4d7d829edf69abe5c426fe2dd4d1ceb05233012a766d346bbba6d6687d5a8d328a2238dfdc77010d03010c7b7d59b44b1940b68bb7bd767ff90c5efd84a58843f9240d09e26f2a7a1f0009bd3c3}
\pessHexLine{4a7db14737c5e3a83cbb5c6350dc33ed8b8b7b72e1e8615887f1e07a4e201334ed25fbad4dc3ca2d6be3e4823d0d415ec9675412cc1e9ecef277c472898b4c1fde2fc322e4b63c794b99c62527d2c047ba28f27122d1cd2b726a91581a4ed03824fd76bf3d9ba33d0ecb6c6e7a6c60e16f71608df9a2d81c71465ae0b16bd336231d7af7a73d8fcc1f9864e0543f8bd3e30f75cbb471b338fe8315ea18d3e236}
\pessHexLine{bb37584530598d92b874a24eb759ac6f75d3acbadaf9efbd35af4352934b5d50df8b292b85fa5205e2656e90b992f3a264396d3c00af81c75e81f08ebb67d0d4cf64550344fd62f96e047289924b3aa32e20385f0063adf35a655e0aa74a935c77c9b62d3e2757b6956777f7c70fdbcaa4bb3b22defc7448ca5b0040d05b4f063804a882a9c1685f41db95b6ad6dc0d42102ce04299f3a080f0184fc48b0fab4}
\pessHexLine{0ec3e43dffe38bf7510e3a390596719620573441afd3a567d22163423118915e638a78d34b689aa86ec6f4a76e51a0adab89c951517fd1c7eba8f257cab6786c1fa0c2b795abb63b5a1ba1866deb150e386fedd2bfc0ae46bef7c4e9652ae5fbb52ab1485c8b25e2526f0a72c9518f555c1766f77bc48d54faba15b9f27d74dd08f5b4564b593d9dc9155fbb722be835f66e43142c11d3129f3a2bc0a8b99715}
\pessHexLine{fc937ed231d5935fd36073b89393a38dd834edf4f909cd3be96dbd241926ca9cb59ab6f1aa80db7821d14dd27becf6b098b702f7c798fc42c7e151d8fb4238f23a875e8418b7129c9662c1a8db87adef3cb06955e42adc95eddfc99294f3108328f9f78708e9adde6d6575cda146214db2949ec67cbc27e3be0502e3b642a88a4d1efc675e8b89465f8398c27fbaf0037469c2e64a66324513baa193e44e44c0}
\pessHexLine{620d4202066ca666b867a61428de35f6c4a0d903326074cdef7f38f70f8442dec99cbb504bb992e64611b4cb422e57f5ae015b798266ad79ccd7203977766cac2ae5ef8d6aa50b63b4866611db005dd6cb462c7aee1e028db37d05481ae134bb63f9dcde7ff8b0857d6cdd8b460e42d112e70af7d8ec06f06155b957c7ef1feabeb0cd4504658354f2d6961255d16100b09b9e11dd90b53be682ba91f6417018}
\pessHexLine{d6af5a004eb1f61738e38591f821149b1e311ebf0763104ebbeb664a43479aac8304339b9dcacbf6dce28a2ee8baffee4fdb70b10de57b7d6707fbea5c7a89405add39ba6b8e4595d522b1e9d941de68dd28e3905dbfa77160b29936726f07a295419e5ebadcdebd9aa669fef23ac578f883ae6821b9d2bd67b463ca4263d74a4e77c1c0bf5ae78a0ba257b8c29bbd409f5f86ff100361432b5f5bb1d8062e28}
\pessHexLine{7dab0cbf0c8ff78cbd01a53a37d7aa454637bd5b2f1157e484a0b96e4713c1cd00dab8002f5dcb925d81e517ddf44eefb549a9fbfb57a0ce9bf081f0a6f41f304a2613ed5834431b4d48d751899770524de84017b6d138bf5b0d019a68c0360741b0c05108980e7ecd2061243789b9b9a5294af002312f704c0d6a35f4e3931e697354194ce3ec04daeb2d5a6ba3e99e4c8200f9e3c98f0e80f03c03bebfee0c}
\pessHexLine{8c13007dd01a8e2434d7766d2b736997736d977dbb4adfdcb510355fdcd5b1e7b0225fdcc52929e09ae69b73af17f8ef469a1c08becaf02601dccba6f9d3b01b058c4faf3875638ed92488ae2938b42df93a256cee0104e525d3db5191fb4e29521360386617917039c200306f560d328c5d8f75bc5f1f0736cb78d8820d76738faee5d9c20383dd9703887ee7b31b7070f0bd95bee8703fa426c609028a49c7}
\pessHexLine{f65c3ae69162be561463fb862fcc3c8859b02f19fb950fdc96f8ff504b0304140000000800000021007ead4b1b260a0000ed2000002f000000416e616c797369732f436f6e6372657465416c6c6f6361746f72547261636b6564576f726b73706163652e6c65616ed559cb6e1bc915ddf32b2a3bbed48e688c33e3d80b59b69199b10d4332602086dc28b28b6441dd55adaa6a519431401641e06c03643d9b2c}
\pessHexLine{922fc83e9fa22fc9b955d5cde643b22cdb4032c058643deefbde73eb5216a5368e1d289e2fadb4c9a15613239c38c8733de14e9bd74616dc2c5f8a429b65477eeaf83395955a2ad7e9dcdbfb0dc3b615e69c3b792e989545953bae84ae2ccbb1b2b7d02663635da9ccb2a936cccd0573864f4e45c6b025151877b8317c69999e32ce8ce0933936cb7046aa73e22ab54ad8b37361963830c1456c2d8c7482157c}
\pessHexLine{c9c6829d8ad2758823ab9493394eb9caa8215b4837f74cb5913370cb99850a7c26185799dfe046288e5599e7ac34c20ae512b677afa378212ca410ecf5b3e3e36d33bc095abcd5e6d41feb74742914db3a7774f092dd6c72f6a37262260c486507244d4dc9405752fd603211d662817453b3676aa261b959b3f014aa39dbba70c4d569201249bf9e732bd6b91d55ea48585d19d0aed7fe2078964b259e54d94c}
\pessHexLine{b840e1b53cd72e4a705cf03c3f26ff54391456504b1765e5f83887f3036f0a8b3df2956293285ff0fa42ef951c449ca00883f62cfa9d3c21bc6f6d65c1929c3b3530ffb0a395805324c2cbff259bb1c06d5cc91cc748efa958088a2cae2003f17512ae63b405a373e89375ea580b0199f3a5ae1c2b7384298798ca226883db21aa36a2a8b9a574deb2eec2b287ec85b48e5dfdf9ef3dd62df1d57f7af74afc51}
\pessHexLine{18cdba85865140efdd092b7b27ec6187e1bfeecd9e4f4a32ee13a92c0383b2978c121fd5965dfdf51fec77fdac7c1bd867c1c3a0edcf0d1eb0878fd978091eb970aca06f6dfe71ddf953d2bd106a8634d8a48253738e8c813b48bbdfb2478152d028a1d5b43e13c57a78778d1e7b833036ea17830703d7efdeef77f1b937f8bed728c390bd530dbfde9689bf6316ec1dc5a1cc451a980dc7fae2d889d2a6b957}
\pessHexLine{fda4134ec5dd6e56a63104d25eb24fbb13440f8ac22ee1822bba5d37d8efc555070fd496c935451f998dbb04e50f2c53fa837a33271774ed5c2fd8be2753404da60b31e3647c9553485281d22a5fb2779ed249c89f9f85287ddad451efe37de8970437b904cf3aa6eb70ae2b5a289d9d50d87c4d741ae93cc7152ac1630d8e70ae959447b808db095f7de9722650cf91a3a6a06ae9532213d3b01c9d1062f283}
\pessHexLine{0a29f00bfbb010a46b3b437e615d6e104cec00ff2a160ff4c20d182b062865d56394812259d8b8a49b255d2f65b46278262b0aaa24b834ee1dd25e1d2d4fa5af40103129f8a920f22097796a99a41c9f08ff85ea102c14485cd60ce792b06199ec27fb71aba4ad4b5a48ce791e167ff41c131431b77c256897c287c3e8d22d991a740122a5d1542f51fa0e459e5bac6e05f453326802b6e1043ef4065f54323a}
\pessHexLine{4de9f2be4aeb02061fdfcd555e9a6dbfd3618ae596ca3b35febe7f0b9d370ad9ff633cb0745740f8d25072e9655dc712725b537a814e30fd7575de1bfa1666bc4501ddb8e4fdfac2d78de067b46e65ac430b3bd476580e2f8787c3ecc46ffb9ab52a935f31dcbf102309a08270d7847f29f8e99d12202423820b3b712d865a28e5fc02b0ca147a81b1f4f4ea43b62a122b2fc5c6b14fe5d30ffd96555769e1c3}
\pessHexLine{c4b739adc0de366b6ab42e3c2d92d84bd4254002181931cdd94e37f5484971c12740a9ada2412e4ad0aac3eedd156a79707a039cb0e8cf18ba41bdf059a495470f2b727481e8df0ac16d65f0011db5ccaad86e4b0013daac2740a04ea91d5a6dc9f37588238388d0390adf16c2237311a84fa581cb04bd257ce7eea895740d46d53cd7ccdb5575a7d60de9bfd6c69d359bc8faba0b7e19e9d48d6e72e49f1c08}
\pessHexLine{bfde0aba769682d237026b5d72823530ee6ed6ab1e2884eb704b298c5b36f0c276b69444f9ead77fd65d8612e9a53f04df64622233018a2689cb57bffeeb4ea854ab9ef8fe3b1c0b663b6397316347fd2f87a8da55ed80fbda9ef2c2ee8c09b5d289522fd6a14f01dafe77fdcfb3d7607fb4866edf2a640881be5acc7c4be0bad15ab7c0b05df75180ae81b18d18f989661649362cbf12a2dd2655be2459ae83}
\pessHexLine{b7add4a911eeacc6b85de9333f8b2fbcb3086c015270e9111bbdc78dc140db5e136811f736d6bd482a12b0652e1dc15e038b78832228bacd026eae088efa633f5478427c03f210118a7b62e465d8bed77b3f2201bf7bd01fbd57787cbd5f23f27e14c910d040f98f7f6217571f3f06a187ece2d1d9b728176cff411baa5b49ee33c303f12eac5e0f9800d881309ce3dd41460f660d7621b52e3f13c77755d696}
\pessHexLine{0237413a9f34031b3c06832093d0ae299ac8083b475e15c2cc2097d2196294e756c7f15e676dca46ef71bc6dad567bb8bce7472ca6f2ed38f6ac1bb20aef5b0d1c3702d750cdfc90cf76f0c9334d205265d74777de70cdf0864647b4ddb41acd60a963698219d3882680745e09e187663cc84b1d0b47bf022969b834c9693405b5a52a2b3471ed511051a312789a06a53f1c20a4de2c4bd147ae4d0a1a051db0}
\pessHexLine{abbffc2dfefb44eb1c7177d164e0411d5ddd63503a84f609917c0bc1e80b23121748b2918faefb7dda7ce539859d26be6884b193c4b0b942c5cd7b2e95d3a07b88252cffe7df31462896a671655530bd84cd3409e2d7d9b8dfbb376a3673dac49ea3f754d12c9bb89c0198e272188e88a91f426d9a9014cb57c7c2ace49a7366752ec61e4dbbe85338948a337fee06ebe6bd64ffa67dd3f38fb64668aa7d79ad}
\pessHexLine{bf891f1e3726694115632dc4c98766481e8fc75232d2da0299e724deab01681db488447182d696f55b3015c73194212912b711046d2f6a0ca75240ebf0733ad3c8c9b6509f16e8f735c4f8c12d8508ee85c48b03a65311c7b405b7a796cda49fb2ead894536ac671bd4f3c98c60f7ce30c69f52890d4c6cbf8f844308a491526fb48363e1e1b711eb68ef8e2aee3257fe2997210ba69d56f9c098461431c3034}
\pessHexLine{3d57586dd0ebe68181d818186019cf29200b15966e203518040ebd1dcf5dff887b2e95b4f3a436f921ac2d334e05ec90891ec567a71e84af3f747dcac4d9fb974c7a565567bcfc592ce38b905ce11febf7fbeb0bed96e0732614779a4fb433a49662f899763c59b55235e05525a14d808392a2d5d9d54f4243167e1c618e9762b8ca85a7af030ed96187328270bafe416bf5cb86cf83809d489389161794749e}
\pessHexLine{69aef529b06f213337f749d5699a097af98a26ff3472c488b34a12b68d97add1eefa7876f7dcc387c5ffcaf023367b8ea2f7e1b6ef9363bf539f0b1d14f3c7139a5f0f3642cfe903fae5c833eadfdf9846aef7b7d4134afc7d4e9de9f55486b1286f894698911ce9c573df715e43e29d3cb971be33e8eea64b3e7aaeb583cf940bfa5ec3217495a4532f3e0f9ae959815b46f29c8cbe7e79e32df1e0876bda56}
\pessHexLine{aa613e607775ad7716b4f9e508687e33e5745a934efdc3f3d6f437518e3c99c6831e4389f7d62f58c432da056609dfa28cb1d3e65996face2549eadba11dd9d1a1ec2a96cd331a67a92ae3da8e5a8d93f5417c7cfe0d477c419838656b84597b3fb6c9c64eb31558292adc742a27ad5fca76077acbb683ebf1225d915999df6fb49c166bb54081c4ffb7fd11febf504b0304140000000800000021008c8ae8d2}
\pessHexLine{4d040000110c000028000000416e616c797369732f436f6e6372657465416c6c6f6361746f725472616e7369656e742e6c65616ecd56c16edb4610bdf32ba637b1609838682f015c40916b34456208b68102350c62cd1d4984c9ddcdeed2326df45614edb1057acea587f6b7fc259dd92565d99612b7eea1322c9133c3d99df7e6cdb26a8cb61ec64ad49dab5c3ed1aab4e8715cd7ba145edb4314e502e5b1ad}
\pessHexLine{f0c88b79a5e649f5a967a6c22f26da7449f2fcd9673059083b47f0c88f09db81a75c6028c6c14c5b10750dc6a211162558bd7419e0052a582ee88bae6c97e89a3dda835012fc0241e112bc38ab114a8d9795f321137b646b85afb4023d03c1e9e0acad6a99c3b3e789120d3a234a84e9d747470ff77d6c45798ef23b6dcf4358a20d6d616b79f046799ca33d6cd5213addda12dd609b2e84c377d868de7dcc62}
\pessHexLine{2d96bcb3714971abc06f50c8ba52f8ba9573f430ad2eb4bf1b41db91638b4a248a76a21bd3c6ca5d4c9738f48536a1e6465c523eebcf5078075f7cf9823ef7fc8758eea1f10b606792489cf5548c960e5ec15bc6f2e6c7df531819b0206149c6707f7280dfa3d5306ab46cebd6c1c92998f43401fa5cfb18f5038cbc304837fb95024af4d36fe1caa4f06a97226f7efe15aa8c5999a238075ad1c20855db2091}
\pessHexLine{86b42457ffba528e5da64f56a569ef9908438ebc4635a702686f699a2444bab6d8c42a0ac2850bd1ffb0165e2e3d7d728d2130c2190a888b86f09b5ffe809d179f532309625b1e070a6f8b196de8a53c742ec472d693319a70d6d16a8eb4085ad51d9c8465b33bf9b3ad49b3b1b5a2cbbd668c0a3ddb57195fe58d306b77ae6de25da86bbf55a1e172eec14218537719154eed95376d5d5030038597a2f4d0db}
\pessHexLine{39418dec8259aba0820276bf0ac946d40385e12628f82fcdbd1544fbe840c46cf454fc9979f2073399849485ade60b0f79cedc73f74aa4a5a601f36b355074bd440e5bef02e24dd8860c63faa6e91203d2f8446ccf9a0438616c07c9ef55a1621a5a84cc390225c8890efe214a4656c8aa75bdb567320db7921615aa8c4f18e11cca3eff15e767eb8242683ae43bf94e74bd092be734267d77807015ecb199fa}
\pessHexLine{75af3838bf10355dbd0cbf5bb630c99721f8e5ad3c024cc54a24ff0eaa40dd1ae01cd537f68329b9c76139454cb0ae63e8d0b58c034f9bdd7edfbd49af4cda3d868d288c0182ff80011219b95628f7c622f2d28f8415336baebb940565d0c819a01ef47b9fb34d7cf53a5865d92007f2b56ac627e2a7200f44bd159d6ef921b9362be88cd52e33d9553661cdea06e722aaa941e15a3a88a79bcf04c26e3896de}
\pessHexLine{f59147fc7ad0d698d3c94227159595deaa6923a0928df74118da827d470dbd13acf22e19c1813c63ab061fc6181b8202cabc98b174e85adfad94051b273b27baf9f0e780b2c2e22a049d75045e59499ab461c1bcf7dc7cf82bb933e077c24cbe27b501c3e2a347d2fbe1307a34a8417d7709e2a1b0558143b27c66e9c527f644dcc8fb28829518ff1f34b19c60e3c9fc119e42ef6ea4695bc62730bf4dda6b6d}
\pessHexLine{f034056fa2acd6cb8d2236d93293d9bdc6f95657cae7724dd5a824ff3ff695f76f504b030414000000080000002100ee3db144e5280000d1bd000023000000416e616c797369732f436f6e6372657465416c6c6f6361746f72547269652e6c65616eed7ddb8e234776e03bbf22f661a064338baa2a0decdd926a846e8d0c0f46b605b5ec79689439493258cc2e3293ca4c56b15a1ac01e2c0ced3e2d1630fce8}
\pessHexLine{c56200ef7ec1bedb7fd25fb2e716b7cc489255adbb1a82a46266645c4e9cfb3971225f6fcaaa514f8b6c755fe7f5f8a3b29855bad14f57ab7296356535c8b9c55fe635fcca67d96afc9ba2d1d7bafa6c5b7ca6eb725bcd743d18bc7bf29fd45355375993cf5495cdf39d6aaa5cab6936bbd17335bd576535cf8bacba5777f0573d86d6d32a2b664b851deb5a95c5ea5e354b3da8f3575a950b9537b55ae945a3}
\pessHexLine{7218b0ba8591d5e74bad74315b95755e5cdbe76a0e33aed67901bd4007aacaaf97cd60b6cc57f3776a352db7c51cc64d5556cc955e6f9a7b556fa74da5a1f9ac2ceaed5aaba25433bd5ac1b44ede1d14d95ad79b6ca6d5a71f3f7fde85c9e7b0b041b9d1851250fc0e56f4b4d245a63a6d4d93bfd4d97c05337cb60578c0c2a240dc54f96dd66858cf42d5f975a1e7d8b34a5ea90bf5fabffe6948fffb677571}
\pessHexLine{a9f2853a55afffdb9fd42b5c71a1ce9fbc1a1759f3745a2bbdaab5f7fbe42cd2eddf65abad56c9963be47eff24fd6e7f717e79cabd26db77cf4d13eaf624c147a3b3e0bba19b387c057bb996512615821ed060132c219882b7cc57437509eb81594cef074acdb21a36e895bacb9b25fcfc0a50e2afb3061e5cfe0aba586fd40bafa3d4f573458d0b7dfd7c3b9b517378a0f813c2b117ae6d8afb20809ac827f2}
\pessHexLine{8c7f4c8ab2817f0bf8990242eac9220338a4fe1aaea8fb65760b483b9fc3fa92f327c9abd1d9f0e46cf88b73d8a4ff055b458b52e55a5f67d4bcba532fb03bfdc584b0153fe58eb80dd0d30961fb12f0862846cd810201ebb779bd04b864867a1655b9865f2b9d2dba34950d2abd029284b909ca2ba4ae54dd017168f9cc34467a9bc18e354428bc42b5c9ee57653627ba40fc01b2b881352209a8d7fff43fd5}
\pessHexLine{27302bc40502fa98a90b36e805efc298fa4fa8d7f446dfd7437c0900a22700237571a1f0f9789d6d3c94e78f652d2b55c957c851f035f005fa32a1d9acd468c4f3aa00150d0ae28309b11a95343263c43efea619c2d48aeb660928e77a6d2cf2e5c57c3b6bf2b280671601edeaaac58a1ed0ea66f484b175468dd5eb7ffd3f6ec9affff5ffbe2f088b43a776b814d0799ccde79359b95e33bcbc15e72b95570e}
\pessHexLine{d75b9fe6ab34afaedef7b1e5a36cb6840d33fb7c97cf9b65ad16c0823255eb2fb6ba6872e0957a9dd7352e6c93d5ccee64ad80239f64f7e51616bcd495762b764be58d34c49fe0eae087a000f0016f0909726e86aa694ebc9cb1fd42861af2d47f53d41b3d6b94bed5201f486e14e51ce8a9001e4c5c9b5ed01c56381abd684a554e9b2c2f586ac8ba795b6b961580d6db55a3ea6556896c0019760d620880bb}
\pessHexLine{5e6f9b6c0a5400cba05e6b8be42b86838fe6fce43ffe851830ffaf85f209ff999ea667c37dc8cf8f1992f8343d1b1105f0c453efefd1f9304208c42556ba61d908082bb35dd9170263fba6a23789ed06be1b9f8fcff88f336e3e3e83799837237e047fa5f2e8dc3e3a1fbd27bbf6f13a47d9ac361550dc5c570cf26c36dbaeb72b927df0e616d0aeb64839cf9a8c39d654032f1bccca4d0e380b6c5d03f67aa2}
\pessHexLine{9da76a3744e350066902be13fee86c4caa0041560477fc23dc1ade835ded35f258d3c5c5ae1e2fcad5bc52c9625b8024c1b189209dc8bab8402ca6efd3f79eececcebdd7da394b0c8e08eca876dfa0abcfccd6d18a7923b199dfe613d9776a42fd990fc767bcd3b00a3be290a6f8096d756a1b9e8fcc43decfb600c7be2744dfc92ea07186a37b824a000dfa306001dbddb599fe68c45d775830ccc0f2e08237}
\pessHexLine{ca7060d4dfd40e5be44bc72cf3e55577494c0c51912074024201c9e25b95083b9607a67d3fc3e7397558be1370b445b7ac45b9d544b647258429de2acf680f86b4561687bdb06fd4b52e7495adf2574897d4eacd971f2c116797e234ae8e03896d9ffa5bcaf04971dde36c03caf97c0202ae9c5d31b37a56c23450e4c1a4b635aa3e883a4d060ca0d8aea7ba428b0374fa2ac365d70afe02e981d245b3fe351e}
\pessHexLine{207743153eab149a1b0a3441b01a4a104db540824c0eeeb802f895158b942e06de1cd83226631f2dcf47bdbb784e86c07ff6b4a36674fee8adec82daf67bf5867bec3a7adfaac2d1fd761ab59171f0265c7fe561b16b6e251f7463d9a6a7f9f72ecbeaddbeadf45be07f7f81633e73f68ed5083eadca4d4b03f8bcdaea3d929f7e5e7af25dbdfefadfe0df7f50bbd75f7f4daa80da192b0eb7f4594c0d36937a}
\pessHexLine{060ff07bf7bbeaf2bc356030ca5c22119514ead66a630b54f72fe0018e34cb809e7258456190effcc92d98791fa8f3bfc74f9f61e3c2e214c19ae08cbd8c1b98603d013d2b418d76d54cd0c698d47a8530703d0fed9777258cec4648fc5663fc982c033299d050da9477931a8c310f6d80c2d15b70579ac1350f8e4d577a82ff635c48a08fb99ee57320b409ce605ba09852665583cece8706046ad1eacb4209}
\pessHexLine{0afc2120dc7a9301500271d1822613f27559a261e8b6aa61ed99c42242e2590bd2645903626ce1bf5f0b8b4ee157cf7eec974dce806811305ba27b88b84d3eb2802b54d8704df43e2f9aaa84b92db7d6b225e64c9c78add713e487ee17c87cfade34e7e1975b1ebf6ef406a608d3d8a5cb5d0a72c54ce3dfff1f758d0d98600d1284385e3099490b6fee8edc7174dc3969e38c721882f0738980c5f5016bdda9}
\pessHexLine{e54e1a0ae604562a0db259c1a67ef0feaf8e606a87807978c20f04378bc23d105fc26ce95f1fca4b2035bdcb6686a435d11f109047eb6db82781759e1877c770683ae60e9193db770ce5335c4eab55d569754ead3a649a17b5ae9a093022f5a523d2b9bab19c6e675c4fc912ff0c59ecd023e87e62f57f26718fde9827a270e41d8be72e79ce43117ce3d3eb2b0dfb2a68c25b645f46c879ef2452996d9acde7}
\pessHexLine{29e043834618d0d395f41572802378c061c4e516d9232796321e5c816a8670e1fd96c986e2ef0d57ff9522449eb3b910c01a09787a3fe19f68b7c2aedf902f14def850387274ec22adf46695cdf447a818a6a41e5ab0a9d7fffd7f7b5d2ff2aa366ceb2b43054b35817f901280b86ef36c356cb580bd92460c4106e4b9db37afa1b4f0db53c30e49cdcaf526079a6fd154e528aa6d1286147423b47261951bb0}
\pessHexLine{b1bb64c74dfae94ca601fb0ee3f51014bc0995da8ea5c8cbc7c16206e3c0612e23b70c6a30111a1da0f78a14169500b255baae71b6436100b20562102fc9736d60f34a2501c79e948b09fc0d1bb37c3534bb9c78ccad671c0bec5dbb43d2bfc6e32118dcb47cf1da3c9d35db6c65f6788e2eb27cbed527e47563e31887630f1bfa73e6a02c37da3a8471bc01fae4e8258739e0f1a2cad65ad4bba506f6ad77ec}
\pessHexLine{af56f52c5b81c9446198d01e32781651b2fa708d11aca37785b8c21a39224c541b3b0e3d0fa867d4554b45eb9945547183ef3d057342f2dd76c01bee3ab15863b88092d90d823094c1d04fab7c8d81b64ff3dbb2793a9b21bae4454c7236b0816d32bfab035b3499eb0dccb05c2c225bf257597d235005a5091b8d76ceba614806342d632a18c4f5bbab8f236e6cdb266f81c85eda16d296b15908b2eee8e8cb}
\pessHexLine{a81f5e7b3f3494351f657563144f314d1107931dfa09bd6882f301d2928826f90191654ce994b92c0341ca73687f6e6306e4db082208f607dacc1c531026b67c2334a9cb0a081c9d8113a2e12e86b4f0c105fb0433f0e72b2293243e8531791aa15bc2044499573e39ded5e37abbb608820aea9e7e80dc8afc8bad46769a024eac567a268eb2543d87c57c54024c71559372db6cb6acc82c5f61c8719915d75a}
\pessHexLine{e6fa9cd6fdeb9c70113b6740a87c8e2b26df65b241d0017ac31481cf9a6e242a4146cc446c188b0b62038d01cd92a4678cc906fd4b301028dcd83e5f2cb03d4806e89d051a46a63fadca7261c2f163e0f7b0503d7fbe5da3398cd0746144f352d18c5555dea9426be09c45097fdc09933e616eb4a93048a4d554df97cce807f0c13bb52f0b5e7160068580e3f4b049d3bce1d053c0e9e1f38904a4be2c7a394d}
\pessHexLine{8ce97bc839f6b80dac7c8da1648c5cce5906dc59c693c0023659a53f8355de91a4ac7b85c194dd208c622c62b15d243c0f3bbefb04a8c8727f0ab5c010b0b3f11179849690802fc61b41d7884d3f44a78e11ff914f6b0d6c80d319ba9f1a0af163dd0e42a99b64da433fd282cd47f2e234e5d3aacaee894610e8c687c3466f20837bfaf458be0fe5d3e8ae78ab8f4af7a31848af02400e33cba0e19df72a8cd0}
\pessHexLine{7b3edc81c7a35b221b4020bbec0c574fa8c27c26b44ed2e099ad3347e64fcfc7e72de3f801d6b6efb2832f80cb0cfd9986ba5565a78b018ea4c3d21972ce8f3a05230821d2f1e7f10eba86dc7d403f23867ac44de539513cf79bf7740fd501fa4d5d7b273e79b53047d09fe5bf1a4da683ce409af9d0f9508c8fb19d84f194ade5bca6900198c59a3cfc4d7ebd2db735058f5d7ed25f97f480d5682024759bd7}
\pessHexLine{397c31e07c0b5296c94c59e6b5f719704ac6b62d7cc2f6850dc27b2177f8c51b233f84ddf14f899302de4b0717a627003f88a2d314fe21738f22dca4b6031fc5f4920b1b48b5493df667f4ffdc31e95ca7a99aa434add4cc4734af7c611f28c927f2a787f944b29bc84829cf05664a13c2eee41df482afc00e3fe33e6029f8e0ddf3145b8d30428d839c9ca190a524256f149ae21c1ae1b67ca7d3ece9238cdc}
\pessHexLine{f342ec2be804a6e9d2af649368ac395924ef9ea3678dd63da45eecb7b4f2bd1f50749fd230185e27f49bd18123bd316448a61691869e21c6160c5b9c15294d53e1aa43d28cd0e4cd5dfc5792bd6880643aa609e543195c5c34478dff915e5194123a71d115d98d6118bdf9bb1cf49a9e3e2d15b50c4cc27e8cecf0fa50fe26b96d89a49683d0b51264982a59122f88d4ff177924f87c0b939910f27cd99dd11f}
\pessHexLine{d4976e46f063e7fef2e7f607d627b02b784acbb36868ec109cbf7b08d3096336e4d9a60e4ead4c1a3ac5d75bcc292d8654da810a64d7b26775144ffcf657e7de5842c07eacf188def19c264d2bbe2e1bbbe624c7d666dd124c8a2f9f9adafd64975d6301f1e23156187610871cb183632057abfb0780ac1e8deedb30a3573df04231487de51d18b14278ad9b8f5736a6c0d35ef6213b4bdcef6655bc678e2ca9}
\pessHexLine{c33e8c788931006ba4233d9b4e8dfdc0aaa0b77e014eb8eb8c525e4f43f5320a27a77b3030af048f22292ac4bf27ecf389b32e0c2ff8ec4b4c9180f14b8b5375192a04b42cf66fcfc9dd2d217afaf82ae60726c6bc6f3e17967bd35b7f3860d2a7e98b2bb24a303fa4b77b0e96f733ea30e930e60fece08a650d4927cb686860164cdcc63c44a970460268159726940f2c286663494f248b52901ef3f1fa06cc}
\pessHexLine{9e971f7f918256a72760285fd998356188de3513c19281753bf15f8caf2fd5f2a5893c7a2305e805eb0af18d04f1955569092a2f3bb6c77237bc72fdbe68a76a47f00074f315a8c7b7fd0295dcc2015eb663023de42cc9b8d13d495a586d46f0028d0df1e88427286d8e0cbd99de1e1d817399593ccf34209794e764e34f6f107a63c9dd7278072926241afd44f3d60c03bf65935d7392ba497424a5b59da02e}
\pessHexLine{8d25372a68ffeef9a59064e71b3fd586811224b92f8bb45e9677818662fbe5bc50a728e15fa9d38db91f9239b0825466960a72a62a0474e0a3dd07b693b34be7b1de0b3c242968677eb2c11ef030b72c9359ca78cfaa11fe358cc534f76eb36bf9881df623f2bf3887cfcfbea93df37a3e6adf4c26eb751a4a95f8feed89d2f6d3a34cde91658c1ef9c78f8f18bf43c2eadb1f0a61ab18187f48d8dce15afe57}
\pessHexLine{c0b97cc4edf9da1c51e8993858ce5e275e8755e0e8eac9e579bf3b9ea47fc6b4173edf321ac9e91663c93886f2fdd0b0f05e4e6337828ef083bd6bd89a341ffd85d9ca4e66053b3ae46d1878a3cc091c14fbb8722e0e9313d1f584089f1524ce6d9a444fbf7488cb75dc8abf851138778ec818729e794339a683a22cd0dd2ac7496a4d0a47e88c40d72d39d2c3cc737e2467fa2209bea03e8fcfc6e283ef2a66}
\pessHexLine{b6570074d8b11b8f147173e6497a0a95d817b671ea72caafbaf3a770b817bef112218d1bf870cea2d1f4fe222f3a47b1509ffc1dbbb7c9fd82ae323a3102d3f516046f8c7bc9f358931ffb42e5633c10fa01b5e74083cf61f069ea438d9100383d3e7c411f5fa556618eb4171c303180c428e094bc6116a4f26134b1c64051d2f6df1896ac5aa3832a024ecafcb7fb265139981901c8c309983cc0b28b11743e}
\pessHexLine{32841539c43fa3ac78a6462090b2e0b411ca98f78e6e55129cf3f246f880d0864e040fa6dbc502bec86bb5018b693be343c2184fc4f460c9b397847d3a8fb8052acdf1986231d73b684d3b6c0e08d588031e3cf12032da22cfe9ff45d71eb10144783f5ee5b77a74308bf741486e46664ce66136db7ae999637dfc05a736ec6eddd0801ff833027db3bcaff13c36c6198a8ccf28a8df14b0bbf91c25a0aef299}
\pessHexLine{926c21cdd18802cfd10d30f08b193b7432107817eb51f63075b9a04887a40721542c94cd116e9ac35e68e7fe09e17f6620a08f5c3ca80eec72d0981f18533c4fd1ee664c25c7f6a93bf6823b5d4f58167c6b1bfe188e86dc0a2747f101c2479e13c74d790fd9eec646bcf8cbdef97cfd6fd2eeae028955db96fc73143ba1e4477de1d3f4b945bad421590ab444a1bc3ebf1d2fe1070559f6e407c897f4001854}
\pessHexLine{6f0fb72c3f36203a728faccf3077520813500e4b2dd5a65ae37504108430ea741346aa9dd4dacf284cffb4de6000a233876a4e37156f77bb69efd4067ec4553e0e3683219af81da25b6612e2a4ff493af7cd0efce4caf59df0ac5915e64e0b7d47911f8422ef0573891cd9445ba26100c6688b609315d7d5d3ea1ab78eda79ac6682992f3d5d52e4dd316191d8468a7a4d992b7f529637db0d1f2da3c448e4c9}
\pessHexLine{efd4c447711e267c6f8a5f2010700b339b99030211dda6efd45e04b9d2cdb62a5a079749c6f2c1e6f074194de18745bfe2180c7dd5c7f249caaf91786b17df8ef217fabce028af21ea969eb77362ff493ce618613b911218640d4caa83a2f23bdb0da72db28716332edae2d86cd271cc1675f0d6d650a33c8c3a167ad7c848bd5d794c8a3c6d892fe763edcf3c53ba8fcba880cde0345a8f00048e57ec651508}
\pessHexLine{acc7ab6ecc30a00fe6186222aa4fb3bc7a3e2b377a30b8cdaa9cccc7bdb8228963ca668159dcb1dfef4520f9de7be27a6aebbcaec7cd5d17c1a4a728d1d791f6fbf2d64253930e42b4788359b70da21d5860874e367791b0060e3411c199f0b0e1700e3804d4cddd70afda663ee3dc882e029bf713eae92c969d292dc8e0b183cf4d7e684e158b28df120b2f64f397d90c034fb0b4b2e11ec814abf4351e621e}
\pessHexLine{abe7dba994fe20aee8e4538dd9fa6c38480e3f7c105853889b76178e848e7b8400104a7660b687ca984cea3bbf5a4b5e4d363ac3535b891dfec078d0c3704c1f5d12d35a673b6369e1c3e4a124300cd91676f2fa8ffff800e4e0b93c681e434f31f3d8180d98b6d4780290a7cb5fb9e3ac06647bcd80f6f7a9ac30755b94c2dccdb9790e79e003ebfc7b10fd3d18fc572d7c10d3e7a118612c268669dc6adac7}
\pessHexLine{087bec291c3f8def0b771fec4cf738318f38f103a1119be6d85546ec9c0e4605660c17a82291dfd2fc1fc4fa1cb6b6683b388d6aa422a60fe581fd206ab9af1d3d98b960322bea66b01a51d45d8c3950d17c864b7088e969a6d76f6c67e48cd25ea24f42a1380c0e37bcfea7ffe1c9a603433afdc55bfee340da223f3628409b412608fff9a3227678837f7534faa8a2fe20b81d52e865ec7fec51ea0d6803d5}
\pessHexLine{de7e63de624ab86498ef1dea8fbccc43bb18e36243e13cca9f86f4e75a196b0314c31e8323601847c08fe3353d9db5b0fc88eec881ad410ff194d48ebe42d9cfe89fb55e595be59120496125d4373887da4f78463d236b3ecb8a9b23123f931be74ffc9b0de9ce360915b3663f30d9a7ec4eac81db98d282b1d4d39be1500a1aa2fbb3cb13785e145479c8d438219dd7c4a13685ea40e2e7a8beb8b9fad012bb}
\pessHexLine{0d8a2db113b70a9713a45e707fe9f286d28baef6bd72fbc33cd06eabb80c9c3381d43f609c37b287993c2eabe664bacd57cd207037a462dea0db799e5758aa0dbfa225658b061dfff0b5c448812163491c6f9b9991fc56df738dccbd160e4527652f2b72ceb883fcb7ae86641b09fa7d05d8b33498524d348fd0bb676a6f87ca9b016397a41a1b9b827cb3372037f16f42b7f6967b98153a6700043f28ff8cf4}
\pessHexLine{df0b66c92d0c76afdf19d0e76cb1fb788bc460bbf31e07295ba4a82c389c77197ab5baa346b770d00a88fbf34fdd7a5247e79cc74d3f6e4d4dcffd522dea047a089af541cbf383e69453e249a9a977a4a98b869db6e7c46c2c361a9f2c9551c17480b03dbe65864dc0a72c555bd98412380d7b59ebacde569eb92a9a8250be545a34ae4f623e68d0b2058a9b3268ba4712d7597dc352c4d51ae5eed9b7fa40de}
\pessHexLine{c1c8cc088e9ef79e73639ff281b77994bbb4cf1e5a79c3a5776f690bb88052b281ade42285d4076ec80127a630a61e9cd98cf97cf4edb829b1ec6dc895605121d3391d8ea7003c77ee02bee788367d7ef5e140ed137846d7106a03c1f71d005ad6718d85212f8e01d43e9d6d0fbc7c8db0dd6c336ef8c4310d1041385ebcbfe00df3b19e750a2940239fa779eca83b46bab7abbeb7d7ba492dffb2c43ac9175c}
\pessHexLine{2c515132306b0bdf160e1a3e15613ca7571f0a464e84eb1cc1770815bc72ca6cc4b4ab8d60f63ef6cf67ed315de9c320b51d9a1b8e1598a9a23a059ccc56f88b3bdec48fc6a17290f35c3a03cffc523682942b475d6aae0b3a7f853b26a5672d75cef05361fd8d4d80609598b5a9d5bde579d0f9c3f89d91da7412597d56de0d8d44a719f408f5bd1c2e69897c1e99b3adbc7437ff2073600b05e7948df8a7d9}
\pessHexLine{dc325208b7d84b6d49ef48de4fafde331e313f3e04e6a07558c70a861ff52c339e3212f39c1f3a002eee839e2ff79eff3e62e33bd137cf3c0f66d65a9eb30c99aa4234f5d433566910befebe3b9b782fb3a32a9dde34da930830e9ac3facff98451d0c371eafdb2587f1680fc1d8a36b9a4a4b5cb435f06eb8fd0d89d26d4e5b3997f7e1b71ee065a622c32904ef1c470f813fa85495a90b10c0722875c0fa15}
\pessHexLine{7aa7cf3b75beabcd3f44aba655ef57acb1494cb77e98940bf56bb7edc48a9326abae7513926f5c476953df51bc5349ff9736edf5804ed3fdd67ab1544483e459a1f7a9fba1c1b747a38bdf8c959453e95a749553aebf6136fda1fc2a92bf1276913275a607d9d995bdcae268ea7247f304173cd7ceba9c6bcacbbb2b4f303bd2b95b5230a11a5de578c2892e6ee08b5738cd12f51ac3d4061220c98ba674c92a}
\pessHexLine{1807845955d53daf37333998b56e6077009000dd20e1845e4801891f6726dee10acb98807d3e3a7f9278f9c752a236f1f3f34efc38139e6df893a0f8d9594f5de6b9452d31c90f663c9c07d9b8a9ea14694955181be4c4b3b2f6ee02e0e2d30ddfcf1129790cb828471e3c7dd2de3af3409d888ff74f01cb5d9f56970f7ba6577452d3cc6048854682c9614fcf377ae675d1bd83e4c59577ff0874767141a362}
\pessHexLine{71ffaefa654e560414381ad981f0d3aeb58caf27a6d650644d49f0bd571bcc8182bfea1c52a4c77b6bdd13a3c2567ebd7b335e6a07480d18fd706fbe0ccb87b572fc11fb9fb1eaf828f086f5b903b98345673aaf039e97d8d109666894638644ec5e826756b047a11f742440b79bf1cdc1dc0ce39d9948ed3e00a46385e8a38864ab1fdada87ad3575b3cfa105f0416c977e97f5a5fcb287583631806cbafbe0}
\pessHexLine{406dea28a04304bef280ae2abf8e1fc7b26d3566293499d3869a1a477e458b4074db7d899645de05659177ec3e49969baf96f5f02b5b45ded668c2510161612a9bc80baa185db76a422db90628e2111e138165cb94e1415f1950f8ef900a89d211239f4ecbc5a226bd30a0522f4225849aa2efe557ea947e4e2e2e26299604300f2aa05c409f7c7446f86ef87e3592ee11fa3d18bbe72078871e7d27c5de93e0}
\pessHexLine{21cf1cba632d2419ec91169710ee1d953353261ac5d43d136067b142275c861dae1fbc8c84e25b981b1c1fa739c74bcd62f6a05ee5eb5395f76273a517a05c515346bb0f278c222fb19f0f2743951b14120db6bde453b3c4aa2bcd425bd2182586f5e329f7f010b33b3b678f149a52e83d67131dba0cfd9dab8791239019a9ce6d6114394c97ecea8bcb23d6e41f7ce4039b5c840fc9ac333b5ac04be33e8ec3}
\pessHexLine{328962ff4b422487498c2a2f6378645f45009f513ec73eb96b84b69c0f8c88b4ee31412729fb4f0706fd7230bbdb7538b888ccb602133f36187c9a869239b2c45f5392fd1e3917cab843022638481857b862e709e9306177d187cf147e10394e98a56d18dbf38491c38491d6fb4f1386ab32870ad112fc1dda19527c93cc05134bb3a9a2f7efd4e602ce02e36a14bb677f36f9a7078ce87c2e8cee47a3f37768}
\pessHexLine{04aee42c43b9e0e37898a915a48612f21d72af465498aee1d752880f1ebbfbfe149fa3cff379c6412b2bdc11012d36f1b43f518de8009373695383455936b0aca2f9b9413c6eca13ee5957517decd9baf6b20f1cafeb36f77a3f9ce51b7e3eeccb2825f3c13ba5e7a3ce40d9d2d671258ce6c2aad8cf1131fab234fbf1a39532db62aed19c591218e41c3b06fbb0359ba522620e137bffe9c01e8976e890600f}
\pessHexLine{f7d97f4a9096f8f05382d1291e3c2c98491651e4b0206aa9c79f12e459f79d12e48d889c129c3cf06c60a423391be867edbf700e00daf5aea8379766d24da6ccd2506fcd293310d684276d6cba246edcca3a664109d99aac1a9afac09efd36521c64f5946fb823af2f4afef0ae05460cf6b4ffbcf845dc903c2254da8a191c622f014ec72c52cfdc7c746c3466d0f618b27ba3a50fe36ad1b0287561c2a2522f}
\pessHexLine{7a1f040641c57437e581d5b60957a215e20e3b6d4d1cca3928383c8bc3b7d9be2f3b7bf6d2ce4a4ea31d312d579d87d8152ec7164ba76946ece8fec06d7c89fe49a1a30ad4c82c1e10ba7e6496c7a1a0b5b0fd6f2287e4cdc3d59cc783d7177ad9f28f864918a4e4bf7e6a316b82d82382d6b17035a3c2f1493eed40f5371ba6e6d9ec0f53c70f55106bf0cb0787f2c25b66371be6fb0b2e3ba7257a04bc5007}
\pessHexLine{1d9a30a036ce4cb3af020faf4c3d5f374f175e48a57a81dd33bf44bd3cf32e82c7759bf9044dedd3b0b141209b5deb3dfc3545fecd43cc20aeadb7ac9dda866a5f56adeefbd37be9fc6458f54ad7b32adfe055e6bdc976171e24ac97295c766fe0d4a42eb556de6eef9faa054594aad8fb2370d1dae049d865ea8f4a79ca692781227c8275aff001812ca865e5e03265c521804c2c7468e1d31740acfd4bd067}
\pessHexLine{d49a4aa938e81b2a925290dce2a2350f7e3e0eb06bd47ec8b16555d5cecd627ab121ddf65677e2bbc1b8666e7ea0d753351f1f4e0863903680604a74797348a3179edb7521451f58d4be684bef72a95f896134ae9981a3d7b2be5faf51ed352cbc4d5807f5e51f644ca683a0eab2bbb25340b6bd5118136a0159e407313c1610cfb4f0d5a3568023e912e8c3faab78775d6658ff2e4fa8316df0cb610c0007a2}
\pessHexLine{2b367812b9fdccc68dc2f089a8b9fa8bc891145102f8722bea8552ae45ac63b6385df52ebe6f50ca516a0c3214199cb7bd2aafc9b25ee43b92734013d883b72c5492b2bca0bbb36c027950274d8663c6774c22b2659181157a39d87324c163d7cf84d0c6be08308108eff9276dce4ff233e5db92e83989502c797eeb40eba7b6cb191eacd0275cd89ce9acc7eae96a65ce00d2711f93005f0f2aa0a2ec1a61d6}
\pessHexLine{c8b591f8fcdebb3e32e3b359147a07b0d6db6953697d42ca78a5e9fc9d9f22ff38c8ee35f9fb13df03116c61dd12da0792dc65c2b643f106d163c62f3908c047a0c81b840b706857e321cd4d5635e8ebb1d753011d0c508f23f89d4c9df7870c61c6683cf46f0b33d6441a0863bba30b50df8a99f88b187de9accecf3accf31fff227a644bbb3be0054a43d61b6698ba48aa17e4613a7aeb9a7b906b8e7d4ef8}
\pessHexLine{fe32c0d6fec0107ef1524623d238b7e15cf4eda2344a6d5c171ba45ebf694be85d997ae08e15519f67d2f58b9757dfab874f620aa1222d8a600b2549a99907e7d3ecb2af02db56167ac80dcae875800c0e688e9df6a23f0e6356346a55bc56570ac3f77647a7a9f2a0ab7e4562997927e6a9f3939cf7d05ca54995f80078ee30187bf7cdde190929d2cdea24b23f9e6201a809d09e877724337b08fd166fd9c4}
\pessHexLine{f287cb134289dfe10b471c1e8db2806f99c0c3597fbf441ea7ecb7618be3c216cc01fb1c9d34bbd0d779dbe7e04cc268c670e8d8a42d0fe2128ee4840128f57589875b6fb5cc0d4fcf52e8922212bca18345ae5773b6c0507fb56563c81253f50a382b1614b7894d5cc20466dd0d6af2b0c9728fcbc6c2d8f1bbd17f79e27b69e810bf3d8460d375d1dde2dd314cc1fbd1f970185c487d748ab3bddc229a581e}
\pessHexLine{cb5a66f3b7730b38e70c671bef174c887ff937fe1a039a129d9f44ae36c51343aac6ea3ec8336b1054582a9cf30408e41b748bec14df5fca59d3687bf34da8609494d50050036d6ab3835cba568e16b93a83ad5b4eb98a7c701df45403a6682928e30934b991d1b8992587815b3379e0e6d167f413da481a06892d233cbc0f5269cd9138c3a23ef998fba67c04694d2d2279d06cf7d7edf2ae5f6618663353ff}
\pessHexLine{0396fed9a0d7daac165efbc5d1132ed67ea1f20fb2fef2abd36e99d52c5e62f5525187e6da60ad70780393a34a31538dd4e009f5b8af482a8de16549d007ae3232cdd7d377ac8245e8e50a4401c4eac6f801f262b6da728164dca8016a02b3b2aaa46eaa609fe433928e36d5588887f053efd5a018bd3a0a5407eb7e826a540b1993835a12aa1c0498d64d133f423d8cf7f747a68631f27f0fba162dacbf1e22}
\pessHexLine{e3c431e974cade67486cc1c5e00101f3792b17ed2516a33c0629dbb96ab16cb597a6daf4be9e84351ae77cd2cab8ed1bdfbf122ec8b8cb1a6f9dfe35e5927116880d22c78940c265951da3e919780ebf254536badd6fa8d84e3a5a2d5f36bb4f6515a27d6395f56f6b599f35bad1a74d597292e050887edc2cf1481808941a64902b1033c8e6201551d15db1ba343795fc3f77a2cd8415e87af802af0b28fdc2}
\pessHexLine{2faea69ed56adb0a6de00c7c2baabe7151f563f42cb625d74fd5b1f81d08bb83dec3b772ef6725f7fa9d44828bdf8c87e73821f836ddf49b4c3725a6f936ddf46dbaa9af44fe10d24d6936f174d3c7269aba05fe74124d352035654850e9e58caf26cee4c6667e062c0ef5c56959c1d85cc8fa64852af0a6a498db583d957c94c1b2246733f7821f21cf3c6191629c49d81f26b6c8d7a0da7f4c1723b27fb9e6}
\pessHexLine{43b2834ccd6108607bdbbca6fc97f55acf73720d66d7aee2357df37c5536a497b387daafce30b69757733506be417ac2151bdee347924b33a1c9caadc4f0f69723bf777c173ca0765ee1692efb830e75f20806b7c4fadf05658f90d47ff92476c9a0f375376e87ed62cc1687176bf75cab8d45cb8dba2b5778bbf9a4fc77daba13da6816eed269079be54a2dab881ffdd85e6d70038fb2a37546c884b6a07fd7}
\pessHexLine{299e0bc3e25b74d10e5d758af10d3cc2656e36e59b3829978cb011ef309d73b52de8b9ae1178a000dcd7ec6e263caecd196cd0a4103fb16c4160199a2f27f0251891d72c82838b63a5568329d7632d9a9e4dc6aa56918a57747d32aa9aa4da9dd0448cfd8468f16751b44096ee15c2f10316ec944d23a5a936593ef74a53591c6de2b5a9584d7fbecc367a5f2da981f202395e1c2706877695a2515f239fb3b5}
\pessHexLine{2a53b56cf79ae63759c58b13056bb046f82f9f3cae3214b34ebc47a5bf5c91d343563158b7f3d14d498dbeb67e2eba1548df18684751f88820fee593e48105c8da07b1dbc4fe5bad374cba62d3da627ab2a4d45c48cce41e3006cea603ea451acd2b640edc8a4398b372733fe611c880c07ea998b09455f0f23e1a58ed78f06bf700331e29dc4879c1c4dc385e9ab29432ac057ff068a040c2e34abb1c54324c}
\pessHexLine{99571caabe36505dbc1cbdd7c2c9d1d9991f306d5529305c09d1fea8406c30354b087ffee4b13158c67011d5f0b0438d52e5830d245351c00f202f4d13b952ab3dcb41803a7f2b17a9d171de7033b0b2a2fabd31c17f4f2f7eef99f7bf1f0f9e46b27f588fa989fd5b4f2155c5972d866ef8040bb081020fade0568777cf9b8dff1c247259d9e4d49f5b12e71eb406a1d7aa9fc3f8ccc7d9c3a23052e8912672}
\pessHexLine{76fae48057caf4738423873d842d126acc9e1d2cbfff132de91041dcb813e8b2878344ca6c74fb4cdbdf06eed8b08a51e7143fdfb1d42dbce939c33a1edd906f6092bcdd69c32fd6242ff85e47d29149eab464514dc228af0675b9ad662c01f8993b854029e32e23c7088bbcc81b5317d62563f4605f7807a963e66ff1b08d876f26b1ac13d527fc560aab2756453cf1955c1f3f7f3efe08383f6cbc7eca8728}
\pessHexLine{ca0acd80c1ff07504b030414000000080000002100d927e35c360700008015000025000000416e616c797369732f436f6e6372657465416c6c6f6361746f72556e72616e6b2e6c65616edd585f6f2435127fef4f51bca06e76b6d9ece340560a399090568036dc21118d464eb733e36c8fddb1ddc94e16a47b389db85724c4e3be9c74dc27e09dfb26f92457556ebbbb93995d10020922ed26b6abcabffa5f6e}
\pessHexLine{b5698df570a445b375ca95c74657567a79d434a612ded863d3692fadcbb2771fbe05cfa4a8a1329b5635b2062bf4735c218183b32df8b554168cad9516760ba2aead744e3aa83babf40a045c76d26ecbecf3b5845a56a6961694731d92080f1be33c182d4158a90558baaa450aa989b206a5dbcec399f2253c7c37d362235d2b2a099f7d7872721ff75f35a1cb4c2b35dc3b84bd6ac2c7f86b25ed17a8c611e3}
\pessHexLine{e013847fd479b341521d6586edbfa89542f5e3f243024bca1e1b6b65e595d1cf0847a6f146b45be7c55923c185a32cbb1256f1cecb4b98c3ed3fbefb3acb6a790e1dc33ff2908baa92adc7c38f94864bb8fde7b7f081314d017963ccf3ae0d6cbc3f50e04e01f30cf0e7a942b3e6275eb67059c4c3fbe4fcfbd3965041ce3ce196ff7d4fa728e92b385dcc60390337831b387c02b93a871e9c83b7dfa6cd4378}
\pessHexLine{4451a0c1998d447a908d9380aacb193c2a58889fcf3d4a30e7e74efa248c9136d283962f50d7432099e702b9d34923cff9e40c0d53adff269a4e26130469057327060e20644098b45f2a7742a818df4140f6888991e006de0f17d0296f02a0b3ab750074adfcbadffd8ad561fd592fbaa54867acf75554282211da5d63202396e4d6de703d7e0ca03ce8f0e0a040fe9bc49e07def2a0dc8816723609cce7f0d3}
\pessHexLine{8f055ffda03f7f1c30c868b1089fece82d9aeaf75621bf7948062df669c2a0762b92a1138c959b74d59208dcaf4805069123c4f9341d8a883970e2d245e9f8f74ddc0d8994efd7bc17e2e0a6281fc3edbffe8d9b6523f5caaf3964b72840e9bae3a4278695d4d28a46dd50a918b8a397d043aa210739b569e1345ebce0a3ca68f4294951ebe8a6b5b8927dc0735ee6297f8a9d715f30c883000e5cdb280fefbf}
\pessHexLine{f7049070255822df6c74b31dae9fb1f17abd9604631148899dfffae9c7d1829783405e72365dc1927463cc6c1fd4631afeef8df87e89cc146cfb65635cbeae828c0c37846eb8101be0c358d6353636e4199a1db7426a6f0a9b995f8bbefca0d161a5aed0f28d59a94a3460cdb5e306762fc8e5e56f13e17463da7e66ae7f76dc0799e86e5c0ff14c81c34a84754f2556564ae2fbe6ef1880bdb03119e417e98a}
\pessHexLine{594c9de819555e0954f2020e03dc7285d054717ab1f885c97700b1407d64cd26d222111b8132eccde9c8a4afc9497bdeeccdc34ad0bcc31252c19d26b3a04ea6fb0316c1f1cb2c298043f886749e042819e8bcd3906c497249403055af5bf8413a927c9136e87e019de3598cfd75fbea874733ae007874fbeabf8998017881b8dfe8cc0162cab3d7f8f30ec600e9f413e14b1c1797c23953cde20ae7a54d5a50}
\pessHexLine{33e19dc5440355baaeaaa6b8dd1a475a6a56fba33616be91459ad4f87796be21aa163d99bd8653f2515c9f6d97c1fd2b63c87134534c4a0d39ee2a39ec6a31a936433d23b9ca4bac07ac348b9bc1dd9d45b261b834491a77fa71af27ad46dba9cdf73d06639863705a88932d2916163b315ab55adf01396ced4279771cf9b5209777408e66eabe5e7e8d1126bf94d640bb08e37588d8138c961a5eea48953b2f}
\pessHexLine{3c55b17bcf83f2844f34baac1e8a69f8ffb3865e216dd1378cfc5ad51460f452791a82ad760f0e3802afb15f7c40cf05cd75192bd41cf8ceb2c126f1a0924d83af25c7b495c0d78df25ba465b9d3ca9f3f7ea71da6f9f961d68f69fc64c1e0769c080cbaa65a4490e8c29e2ef404cccef01ca95dd12746c6750314e5ee93381d93360aa399b946133249c23a2a5f902802cfd85ffda066eb7131c91955c90d11}
\pessHexLine{4f470a3333d58a19a43cf7cb98ee4136ce2f4f3d2c5160419469ccc5e19d5dc96fca3f942753b36527123f0d0f71d68cae8c0dff7012acbb5d9a9a2366c10607922695e433f3822601c252e0bce7785009a30cbdc245e53b1a4a701385c737792888c3439e83aa313483a32d3bab390a30c636326b05c21061c360e2f3ed6d67e5f09980636cc6290f284769296c188ff8dbc1641a626f2edd9fc79da3e7a8eb}
\pessHexLine{1a7ec18e2276873ba38fb8c5300f4f3579fcc2706c70060f0eff022d4acbc1ed537f87d18f92fb009f25412ecd48b7dffc27f6b0704178b38ced92fa743dea860370aaeb34bc602dafd00b596a0a3b502e4de7dbce875620da16258d66de34e3738127c0b3898c3e8a7a21b3b824c245e455da636d57d329604d834b180fa86e60f9ba57ecf87d1028a8c864d3b703f473cc3ece343f9c8e0796389eacd5585c}
\pessHexLine{5f2521c7fad78b0d35b28f9cbbf20b88c8e82624296994cbfb2befdc58dc9f5b46256306f57876582f26a312a630176fa357f6c8aec290f27c1facf1132bcff7f5982294fa90b4a596d7c7d41a38b6f3566ca99024060cd2d8389ec305a66a981cd95efd55f2055629465a7a0c1becfe24beaf11bb1228ce844508cbc09fdff99830a4cc1bca6bb1a78816010d3fdb22c1b289f9536499d435fd7bfdf7c9ff03}
\pessHexLine{504b0304140000000800000021000c12e14d3e060000c013000025000000416e616c797369732f46696e6974654162656c69616e41726974686d657469632e6c65616eb558dd6edc4414bef7531c2e90ec66e3a64d0b5244904208e2024a9570878a35f6ceae27f57a9c197b638722715121b845e20dfa647912ce991fffec6ed2d042a2666767ce9cbff9ce37672a569554359c94ace8b4d0f137a214353f49}
\pessHexLine{792158792af9622132c1cb5a07c24abe3cbbb888470b2f955c2ab6ba600b3e113967d723a953a9eb2078bcff099cca55250a0e9592f326abf7974a36156483283025ea7cc56b9181286b09aca44fbee40a145f0a5d731554d66a0c676bae3ac872a658860bd068ae41d4f8afac9a1a168a5f35bccc3a609a14a150c38a5e4f0cfb8f8392adb8ae58c6ade3930c9cf4be04b2e22560542e601abe68565ca19bc3}
\pessHexLine{d02f8e42a7ccfca848bd93e92702cdeb4456b59025ac58fb2d67aa4e3943e79f3c3fa09f0d81739e7dcdab3a87435c0e02515202c59ac30f155ce75cf100e00d5445a3cda01618178495e299d0a4e2086edffe1d05c19c2f704bccd7988923da7cfbfb5ff09209b53d308a6252396b671d1c7f096dcce673e8ec823551f9b5b08d574d015d14e3a196733e87aab796b973ffc5f9f1ebd4f4395f6a28777dfdaa}
\pessHexLine{11c51cc77e7adba50a574ed0a9f60eb768fdfba638f73e19c1a0ceb9547c657d5398a47ae45b288d7b1186041d0e079f706a8d138812e7dfeddb7738c720756211fa0010e62d7e6fe3738ef9d75440b006868239a9eba6f36904477697ecf3d49a3472dd14f55838dc14c9e49cdba35c47b4df0c9951790c29252463541312ae11ca3d42282fbcc572f0d94b7c1292fe1743c8bb1194aae9a621a53bf6fadd23}
\pessHexLine{949eb59582f0b583e108b105d69b42afc39b510adf8092b21ec3778584419e5f73b1cc6baf26aca41646ff111c7ce164707a2e96a27607f5da2ad419c3ac8519ce5ee0902973bc47d63127938a9221a184b29a02c0cb8cd882a68235b2154b09d7afc1a3c762de1c44a8bd0b0e2be8b157b651643e0b3794e51b3b675250c1151e680e821606aa8907d22389903d42d2fbf42a027bc8b18d364394e03632d3cf}
\pessHexLine{84c6350dad0d3976314b5318242d1d390c82fdb073fce13178842b437a4c484315d1b77088ded44c744f51f7299895b3c457eea92c75cdf05e2877642501314b6688319171c2b4a9a282d7a008fed33bc8713315959837dcec0ffd5661cb56c5ac429e9f43b8c5e91bf956ae38a38d6cef76672194aec9a5a1769d941131cbbd698a9a00cafbd0332731313939b6dd660bbeb8c7aac993ada54104b1bf684a0b}
\pessHexLine{363cb018d9a3feeecc68b25c432534642d729a1683fb4665ff4d0ed41f1a31c769855838eb466de4c62ec268e067cf2d139cf51e8cabcbe16b273f6fd7a1255cd326d0e2ed1fbf2196d6e3d88ee98f6766de87e10476b3f30eb12943bb3ae2033f3b864486e3b0e4255580b811e512fdef29db57069b52b007484fc0713c50e798373eb62e72b6362d9b5c18acf84ae8ed92adbcaf09c4c046d49e9c8c3230d5}
\pessHexLine{75b707bdd60d4ff0a60ccda73f350f3f8d8d270359161dfce4d23f330ce35038f306c89fc4cdd178a65e61c748b936b18d6e09e24d918f33c7ee2ea46976b6cab78f2703d66788edc605512ddaf541af6d1fab3f364eb61de794f5454ef1760f0c98962f35adefe20ab68b28fa7de9946d2e4729cc05eee8ef6c1c4c9204e1a5af4a5231ce608215b8102d4cca378a6bc54a3d42cbc8524b2ad8988c1235d471}
\pessHexLine{6a54bfe790da3b4ec91ae8c80065149dded4938b1db091431f1a4e1c73de44f8e9c1938ef46d288f76dfda7d33f751289aa5b34b3d85123eeaf6e10474ad90c41ae2a8949a42d40fc8e05036ab146f4c0cd153987fcb89d2ee41e2d3e61d466d053eca2a3ded9090aba7dd81e90c0e27ad80ef3971e1d9dee1c1c1a3b0dafbec79f4f3d3f1e59cd856c89a68f79e4f6ed1c4f73e7ed97e767b4f9e0e5791994b}
\pessHexLine{6c7c0fbe8eeebe3fccb1593bb77fbe033ffe907ba1bf150a9ea845f1ff5c02049c87e0c6a6c94d9a2f339dcbebf7b0fea6c9717e8e9fe14b5eae00437b655cb1c1be6035bd46130cda7e60b184c3e564d33969d6e0d99d1cff41d16d73bd8b97fedee3aa6dbb88e9930892ff848fd3077471ecee16ce9051c6e8d933e9d9eea7a2f12121869f3cedd14b3feee55979bcd2cfe6f3334c3b98e3136f4ef5f4b9d1}
\pessHexLine{11f5a25bef4e4c9f5c24fcca36c9a317a83deb38dee2f8114fef62e77f9ba60faf018b86f94801d2e92b60b5c9bae366b9e24b1604d4399be7250deefd5fa97f00504b030414000000080000002100cfa891b525060000811000002a000000416e616c797369732f46696e6974654162656c69616e41726974686d6574696357696474682e6c65616ea557cb6edc3614ddeb2b6e170546b5a33409ba71e214ce}
\pessHexLine{a3e8220fc30e9045900a94c41931a14885a26624a705ba288a765ba0eb6cb2687fcb5fd27b496aa4f1cc3809ea0036c5c7e17d9c7b2e23aa5a1b0b4f992da5c89247ccb2e419b3c9b9b8e091f08b278ac9be114df28350c2f2938c4bc1d48911b6acb8157914ddbcf1159c80352ce790e9561530d70698945088a56884560d309ccd755533231afa160a6cc98157c25a5ee0a7e50b6ea25cf3f95ce4822b0b7c}
\pessHexLine{c964cbac36099cb68683116a01bae686590f8973b8451450e9a295da01aeb429a041f313b8713352ace24d4d769d3e3e3fdfeb01822a3863ab53a3178655347cd656dc887c321c161f8e269eb3397fe1dc9e4c867db406e1e8b80fe15ea2854ff48a933b51c36daa6bf2072ad6fdc899b11967b681dbdfba9f2b1bce78fe88d7b6843bdfe15a54f039343993cc3c10786696c3119cbbef188e8e214f0aae7425}
\pessHexLine{940b2205e5204f1499e42670fa246bdcbc4392181bc3a487ea10ea94090fd46d037589e153049c10d50664541bb16496535ab4e115589d7a76cc1464087ff9dbdf31cc4a1c2977e2f2cf8f594c5f38b8fd13ee388e006644476953da90365cce41c589e409b20d29e0566bbd4a254fe98f118bd2c22ceba1e0b928780c65bc6d880f593adf8e59183df0664e429bc7907b832e3ffcb37624c57f7459abe65a16}
\pessHexLine{9354dc055df1058b0f3f7febe5877fb72d0d2909a64e72e2fe0633a779eb62e83e69e7e4c0270dddb517d101bee080736d2cc5c75d6da2250a01cb2487f76f417932fc424a72035e8a02092eb0be8b4258b1e4a097dc78b5c093bc21413944c5c8655b9024d406cb3fb75e639ab66a92e8056ece4b862587c6c05b6e149750b2066a2d7b623293b0f2f7283c8f5c215007e0b4a46d4072b5b0a553112a0ebf7b}
\pessHexLine{7686a6a28ac05bb8fcfd2fcfe023e7d03883d1f919921006b880e3fb1b9575010770cbef315a5ba8e11d300ca1a08de89d285aee4340f378a188f1441092e7a47eaa70896f92b5870e18813c2c710bdd472220e294c388e3dd3883ce6fcdb0a44d0f494d1e77d0d389f5968361d41fdcdad83e4bacc064421d5f77a63eb8134503911d5550e7677c1d2facfd0676c673c2ed010e2b7946fd001a1aa224653d9a}
\pessHexLine{2414259e3287c28f6aeeacdc883cef3040500f8069a5955e578c2fab8b38880cea4b9be790c60e66929cd225c7b19ed5b5ecb7f0c626713533a9e10bd1e0c0e50766ec1b6c7d5fbf435df29722db526931fd25a95aeceef0360793b00850dce6b42575768dd915e52e0ffdfa6caa71285ec2c7262450d72e71a224907ef02d670d2615d74228e98023c68e5bd0ace178d819283180c19ed08fdf2650a29e4e56}
\pessHexLine{ad1c70e3d8c94a83cf10d00aa3feca91e1f5a02a51c4ac35226b512f5f498dfe823086232304eaca6b38436d784ee736baef66331f13456bdb4d3c09053912b9a1b6bec96264a1c8d1f7299369a4706d196655e0f7c73dac773143a4bab50474f9c7af200e9723b6888fe917ccb0fc177cbd03e7ee398598add60d9515fc5d4b4de4685d96d45a575836ee96311c2b7424a1479940c6849b629c28f05db5b3c6}
\pessHexLine{165c51dd880b925db55d72dd481513a29fba80a53ec70ff1d96699b2e9b00a4912075eefae37c9118a6cb9363d5e2ac758b9a313e2041f0fe1412b6491601173551cba5ca6fee3f5a4f2b073065c6ffca8c3253ab2246742a2c684883d6405666148c866ff84ed104d5463880f05c4909badb41829eaa43b44601daacc3dfb4246bb21a7fbc2b1118dfdc110e50084ce07cfffbfb3c4077a6df16d52e4906dbb}
\pessHexLine{7cad7491ef6cbfefb4fca6a1f579ab7ca7c5f24b50f0ec93c7c01ce51352cd2b14da0a698f306ea564f82e29059e184a991a5740728d0a8bf7cd50b704319b2ca6f8e4988b0e360a3c1edeb46b724d6eeafa49394fba2c6065631dbb621d05fcdeddfbd767c7ed70099ade41302eb0bbb21d4477dcdefbed14920de76019bbc86c9ef962fa51841427fe95dd61d91f7e1f98f0397d6a27d94eb0936ee9ce273a}
\pessHexLine{d7d3569ef936e5a1b0577549083e567c3f19b340597cf961b7ce5c3ce2359103326a7c3689d495b08d6f9c6e1cf6f17876e30e7c5ad06b18d5b009d76da5212573738d5d11fd19b3da84bcc613e87ebd6f473a1b4c684c58c333ae09ee6f7c0fe48a224ca27fe5d3e0daff79ff07504b030414000000080000002100ce0568e466050000700e000029000000416e616c797369732f46696e6974654162656c69}
\pessHexLine{616e4369726375697453616d706c65722e6c65616e9d57cd6ee33610beeb29a63769ab284e80f6903605e274ff80ee36bbd9a2408354a0a591cd8d442a2495d8280ab4c062b13df507686fbdf5215af4d647f1937448fd595edbc16e82c412399c197edf37439a17a554064e04cb179aebe80117dce0c90473cec4b9ac54820f9941edf15d86cf59cae72f14133a43758729b25456c6f3f6f73e80074a166066}
\pessHexLine{085c9495819c6ba3c1482890e94a610a6469276e585ea18ee00428464a6bc89f62864b0189ac84f12a8d1a32c6154cb8606a411f86ec5f906bed361142922313a0704a41508169b2a5894592f3642f9152a5b4d8a057ce98c6368902052545615bd72926920ca7c01452f2924c718e4965285f666884feb9ac22d8dbf7042b50972c4138bb7f7e3ec4e294aba4e2e69c15654eb8c91205e8843e5218f3e997a5}
\pessHexLine{dda354ba9e78563161aae2846c79c6937af7cde099c292a9e1104b534cefbbc456866b4a9bc0ede0fd79825a77b675bc61a612330aca1d168399af04cfa42a604d0fe20ad33a16bcad943325a78a15da135224b22086d92427a63071e1359a58962eeb82cd1f215366828c021f7c34b23fde0d53dcadf8ee0a0a3882e5abdfbf07ff9a9e28165cc1f2f56f762c808be59b1f80874ff11b54d25af0e012fcb431}
\pessHexLine{2c7a439f5937ced8ce90090fdcec4325ab12ae03cf4b31832c67d329b1e38fe1651d9796aac69dff9cec02383a866d451469431f700d2414b02e7c5f85465518d4ff3d8f6a4192e4a024f6acc47605f267f4fe0cae973ffda522aa100add25d88750c7239bd264e101a85bb8682cc2dd39c689548ae8189a3db63ab5f5e094565b865b898f582d554c2f29b6a6ae0017db8d716e50a43bbc296a1c21952895ac}
\pessHexLine{9026ce4923593c45985dd6dcf4f5ab87b0697a6a6924282897edbd2b2ae48d83cf7f0b49eb291c857eb042d34acc16b141eca341569dabe39da852335ad5484b5e5609c20874c3e38ae3f0aefdc475ef8be9d76f95d5efab63478a7c0117e429b66a0cdf4d29d68bcaf29a8b54b1db3175600b460bc5313c6526cae5f410fc838feff9f64d5fd33931fef08030b5cbbab63fe06f3ee40f361d2711da23a22e2e}
\pessHexLine{7f23e601cc7bdeda401b495b0b48fb823eb39e97f94e16372d18d4616b106ed050b8738b3de27486eec1582a01b7c8a733033273a769179cbcf21b84472c6505536977fab993c9226e787285e6eb7ab53fe92078d9b69ac36f27415335a7d26e711e096af7e704f353e7fccc9e95560f517d3c9e9425a9a8996c03474973e04cc837058451408cf47cd469c4557396ec486498f184603da62e4a93cd8aa3e5ab}
\pessHexLine{3f83e58ffffef74f87f68ab65717876b2996ee0c25129a2cc2e17e632e6ed6876446dce4970da3f6392aaa3cd69867b193b63f59402935a740dc2c82a6533564f5b5b12e7172b87cf32bacecbd2ba871106e10a36dffa4af7b6b7caeac82973dda39bb8df17a7b7ca7f826c936c4dce2bcb36dd59798764110350e7ad5273326a85fc7b056c26b8ed6030f19ac67c3a160c2e5eb5f527e439b8a2dfe96291aa1}
\pessHexLine{207493887455c43419aed77c78771221d54fa558feb8bd6d9eb2326c41b5b427524c151cd013ce19b51172e9e2515e2e1bfbacdcae7d6adf56ac9fc1bb768d00e25a362dc22b3d153e47dae398a27ec16ec1ef28bc9da142af23911818a2da4dc574031338ad596a74d153befce3eff722bdf3dac721246a213832635b2f75b8cb4f1aecde2b10b9ed75adabc4de6357853db38fa34fc7f6f1495d4e66516294}
\pessHexLine{d86ed8e14537a8e59b9fe9ee67af7d4efd7e2e6beb9593af4e81f855655e699b08ad739e39d98ee9e5f0de5d2bdaeaf20f5ca3da3f1801ad73d53e0f81677048af1b9db86f14ce0711433ba6b6b0bde430a72f25a34d1db0591336e0af2a772bf84dc1c4d3caa2dbca83a0254809a719f73cbabad9bfbbbfe3fc0f504b030414000000080000002100869dedb7ee080000ae1a000028000000416e616c797369}
\pessHexLine{732f46696e6974654162656c69616e436972637569745769647468732e6c65616ea5195d6fdbc8f15dbf62fb74a4c4f06c390ed2282e10e572c901429a0f17051a38c28a5c490b915c7a97b4ecbb1e700f45913e152dd0e77b29d0f617f4bd3fc5bfa433bbcbe59292edf812c396389cef999d999df0bc14b222cf0a9a5d29aee26f79c12bf66cc1324e8bf7a296097b492ba606fc36c47734e597af69c52fd8}
\pessHexLine{1d888ca6a2ae0683af1ffc8a3c17792e0ab2e005955764cbd36a4d68919292c90709cd32528aecaa1039a7195988ba48554478916475ca8b15d94a51ac06aa9665562bb2aa99524cc5e459d620131029b6a4568c546b4684e42b9094117659663ce115f02aeb2a260fbe1e143467aaa409236f5ebc7fdf55f9399749cdabdfa37a6a204a561095c0474aa67cf55bd0955642da176f6b5a5475fe86a6294b5f5c}
\pessHexLine{b2a4aeb87060e34ecb8f748508b65c8252aca814e9b9b6d8b0d4901a213d872afdea3dff9e91dd98bc91622569dee3e9c7b51045227270045d648c2896a0c603c5aab928b5f239bd7cc5a8ac168c826e87c707f86f704125d7143f6c484e9e90eb3ffde347129cc337904436e4facf7f4758483e5c7ffa89f0e835fb0393023178784682d422e62d6240918d46c63780c243fdf6a5147549cec3c120654b9298}
\pessHexLine{a409664668489e9c90a3e16c74743c184098856439c978ce41d760dae0046bfc3abdfecb3fc7c3eb4f7f05119afb9301817f19abc80cd964ac58410a9e93d4c14f116e45ce34941729bb9c6af642a64c8262c0f61434ff57d7c9dfe565c67208284537c60b24396f5035ab0efaeb3a6792272634712959c215ba7feab86f5b72b2d1df40b7c5d5e0260bd6f48291570856901cca87ae3150567d74ca474dfd2a}
\pessHexLine{3e74086f11d0e844d114d9a49a8a9d0fe6900073f8094c78e35228320f81bde323914f6008bfe1e00e346a6e0fa8f360188f5b8aaf40b777e4fce9f863301b1d86c64a22b7e44329b6735527c9d984246b5aac205fbb8c5b8e4fe7132272b6a28e2f3a411b45ab18bf83ee715e4a14d8e028748b63a1b1c03ba0c43eba607d1e579216e0848a043a0ea4aba58618e125303e786afd0cd680a338544b5e1932ad}
\pessHexLine{69183a5d174db6dee602838a872f6873da8fe6b8ef82f2b6a0ba949b8be51cc43069c244a6c428b15e38461b108a29d89853174b91a590832601fb72538e5a8e8f1f0d830d701a3a177f1c13e042c0ccc723fd6a341ece4297d7ad3fa1a046cda75a435507bc93d9708cc2b52cfd36af33e3747649934a470c4010307c0349da7b06da146c4e99514ebbee7168f0b26a5e6dc55cbb9b654b12144f4e50c130ce}
\pessHexLine{58a86510838818c0d07c2c2b3c5ae33690ec7ec70834d27448d49e28e7ae899737a1762b08b22761aeeb425b9de6608e8175fe02810dd667559f6d17ed1b68a195ed29b144b95a962990c05a41f327a2c8aec807adf319a11519c28bd47b3373509325baac2bd792a63ae9fcfa3ee895cadf157c2964eefa6bbc6ac99a5a1d8e1e0d3b44334141a1e7425531bbd06d763602c647c3e0f1d0518d8e434cc2c3f1}
\pessHexLine{81071b87a3a3035f4b53fd4b32bd878a8b4ec720a33e81199e9e15ab0c8fe21a26279880b42028db84129416bc43d225cd14fb02fa4ad69adc506092bd63cbccf4fd2e65b0a7d7a17bf6811ff61cb41bc5bb1db41342d0727c6314cf6bed53284d8fbac17a38724f0fdb99c068e63acf978f06e58e4d37b6704d13e06c23ca4855ac4403bcc0885297c1fe19804a8867d64b3a4702e83d57cfee9806eeaf3252}
\pessHexLine{e8f6bd27de9df1c28e5ba8dc94aca7cdbb25dd11e785afd0e9d7c4c31886d426bf1d8fc52fe28139deb0a85798c817186421b2d00c9eb7246282b1694f2a9082b3ef5f7fbc2646cb12ea5e70b758d5951bc68766c2d05cf695ed9b3599905502f723499e4e7e63dba137ded5f99d6e58f447dc7b1fdf2ff5804e04980cefeb834695db5df03d5e47cc58b75b061373479beb4e61c7a04042ed6ba873a8283711}
\pessHexLine{fb35741fad1495c9487ac995979600d7578517a63d95c4e19c10e851a56e4e9e53130a175e8d8406ea06fba1cb23b2174fdd165ec03d0f2fce31c5a7e722c549160b44a45fdb6be977c505938ac16ca23f3db4b346ff8a271b56f50f952947bdc286287b2b9b67868da947dfc7d60a1b8bdc50088646f0ebcfd8353285d30e423da82e424baa03ef8dd7005b7460a59d99e1c7803b234b54baa185b8e116b24b}
\pessHexLine{41a549e0fe0f4ffffb2f48ae20a94439b1b181babee5d55a13fd9140752da964e4a4c946ebc8a6e0218e75fb9b1b506d5d434cccdf376b100348761eb59360705b4a9b540ccd0ca48b684265ba3f48966d27402fdb02e33b484676aa9bb80116ce5a7b0f408d732a378dc6365d9b5e18ed557999d1d573ff24aaa8a7c499f17b37d2e3492fcc0ec0db5b6ecf2cddddba1d75d2cf804846efa2b79137d84efc09}
\pessHexLine{56e2bec59e5dbcf35e7ffa9b5965ec5d93354368b0c55217d405d4b80dc1ed48b833dbdd4c6688c256beb6e333a4dbe1e9bed2bb6456bab9b90d01661c5140cd009c536ff40b4e1103fe8c8e8f7f3dd44f1fc7c3e00840c79ef6def8bf4b1d1c8e8786f529dc124fbb46df4cd5883e72c4a7a0b101b6d3a1e6e386c3d376386c6ebaa7f8b08507bb856926443feaf8a26787d9d6b4a171284ee7768ba373b484}
\pessHexLine{def743e1166a25dcb5701d42b7cdad6b5a73c85abd05449510b54085f0861eacb19f200d34d394c578bc14bc347eb61a7f6e72211ba0ed7addedae3e37492c973d51f05a403b4adec8d40e078e674b870cd10998804d82e9af9862bbbeb0f2bb8b0b0d6ce6056f8370fdf3bf5f354398be9d1b8c307ad58c253ef4fae7ffb8010b6f4fcd3254a72306d63f689ad0ec7df4576c6a815652bf8e0fcf6c75717343}
\pessHexLine{02f952e13a18373ef6ec79b69d1c0d379df9607135376d688d397c72a081502d55bd8026bb9910b9cc1a9831d7c90fc0f083a85110ec72a6789b3aa99c5d569b7d3639ad77ec6136e08a55b1aa73dca2c00728f1e4c442eb825f00a7655d104ee6d83602702c3ac73159fe72267a4de395788f8beeec910560839c2317045457253390252fa242e13e899debcd13b60450a8cb14574410856ace530fc1d8ff55}
\pessHexLine{b3566c975273c9576b0844afd691f5c6197c0bd5be5ae791aa9267d92eb5d963d134c567fc30dca0f4e1d26fdbb5c7ab77912b6b51b7ea459d0a1735dc4154240ae67ce56d805891e2ef9dfffbf27f504b0304140000000800000021006c206e7b1c0900009b1a000027000000416e616c797369732f46696e6974654162656c69616e436f656666696369656e74732e6c65616ecd59cd6edcc811becf53544e}
\pessHexLine{26bdd45816f6e48d1268053b1b20f61af66d8509c1217b665a269b149b2369bc086038c66673ca0f903d0458388700d93c41ee7981bcc33c49beea66934d8a9237d91c22c110d9ecfaaffaaaba2d8baaac1b3a5149bed352cf9f48251b71b214b94cd4cba4a87251cfa4ddf4fcf1cb97f367db42d4323d2dc56a25532954339b3d38f8119d505a96752655d208aa45550b8d6f49234b45e58a923ca77493d449}
\pessHexLine{da885a13161345e2bacac1a3a1aa2eb36dda60e32cdda558a3755d6e2b1d61574609ad8c56541b76494ee232c9b74953d6b4c2bf662328c932d9c84b71904bdd505e2699a8e774f060a69242e82a4985557f609f67849ecdca4a28d229fe64f4a95c7f5e899a4568fbe1344fb4966992dbd717ad2aa725bbe87a7699d43259e682be7c45053da2fdbb3ffd8a820b3c4122bda2fd577fe4b590cef65fbf2119d1}
\pessHexLine{33f185a84bde22c3c56c962c97b5b8a49fb1d9f4e898da5d5f3c2d33bb673653a54a216ddb18399958f50ea540439225be08f1789265a7f84841b7b67ff796ae36a21633a2a67cb255746de5fccec999eb26ebe83449ba8f2d104c542455fc1adac6e2222e95b8c784cb1d69e445fb15eee78fc536bf07a29db781ceb0c8df23a7d47c4810b187b468e69c04bc106708612d97f04a55cb4bce2744b8ac454149}
\pessHexLine{136ba9d6307f6870209da3613c5422cf3517a429782ee72da1a487211d4f1a1c5ab567865aad2184bd733ee99d737867c094ce43e61b83babea233df26d8e9f62df0f99fff709ec393540db2e09c6252c2286e7dd6b1362e5fc54ae0bb4f3c732ee90c8d97f25ca45c03ec8bad4a3941e79f768b81e792ded2a4aaf21d0550b7d95562def188e56a154be5de5086719ad419c5e1bca86a3652a02805eddf7ff7}
\pessHexLine{d3b80f2def81ca73bd2b8afdfbbf639f355053439fe16db555e2ba21d94936aeede5f44e9e595724800a6c3beb22bfa02d3f006dd4ba3ea9d7148027fdeb37b726fdf14ff8eb28034268335150790260f0328bf6bffdf52d6ce1c0c7175b79392f57bd8f63cfcb5e3c2ec2a978714541949fa987c8a0c3b678d84fd79fb4f9d06d5a30da1ed0e34b51ef08c5d24886500bb3c87f48d1c2c129525a0320f3bcbc}
\pessHexLine{02a48165b64b32602bcc5000eab5c1c77189b53c77f10af2807ef4a5eae0acb24fa149d4e05ab745a70cbaa1312c458d5adc0dd7e12c2c6e01bb4c6d616dffe61bec92f8030fff15f1b01c95809bfd4d0cf3c24842711e904f133c7c70f468ffeedbf09741f5d1d17df51107d5d67e4f78b359cd5dabe9a828f805f006617c0248d421cb6941715a5cd5d54e2e1aa435de5a5658da2497ec7e91c28ce0634ba0}
\pessHexLine{0015c1d1fd9e43c34031c57098f24d447a535e81d6ee3b3afe9883a8caba88d5b670853069a348a5464ac432c3bb6c7654211a474ec15ae42c738212ed149d7afff66ddcfa839d602a8c511da5c491ebc20647fdadf7f6f541f76568ad0d2e339186c5fbef4c36c0c336e2329c3775a2208873d4247ceb81c527a4728c14b56c367466bc7108fe13b167cf54a5e61900e62e42804fe8ccc578306d6d9b0bb1a8}
\pessHexLine{6b1e2350befc1b0c588508735caf72769a35049f19e14dd6e442ad9b8d715664e20e8dc5352a071cae6250a25deedfbe31442e70e1f02d1c21dd0dbe66c13412f3ca52a2c6457f23663346aeba2c9be75d6ab775ca8dea7a3818d82a853fc6f9fbcae4ef1d05d3f885d205b3257801f17ade4359638716d356eff31431478e7828c8eab66ebf43db5135fb365e20a3b19dab75d8eaafefaa58db736e405cc551}
\pessHexLine{ef4c9a1a0d8c0da1dfb2a583e6d1f6d8c8588cb672c29888ebed32c6a0d7a5c9b4ffbc3ed87a098939eb87cc206b21b6e807cb20e9a1933f610f02c09f9d43fb79ca640c3002b1c5448b32742180a38a57986d29f8b9e2503fc3238a4bdd68133d35dabdcfc0e7ab80730f1f040a61f8733f7258b7f5db22c89b1ba93cec64f272315474559705ebe10b0143e6c794e50aaafafaaaf086b62d8bb1aa8e33ebe9}
\pessHexLine{69896ab74555081c5206f939357316e3bad2308ad3d57330c70224a353c35c6f8b71559d730adecc744457f28839790e30a9f4d4287b878a766a817ea80c56e81177e610cd69fff51f78ca1d8dcc56605fb2ec8c9873f86e216fbee9b5b9203ebcf98dbe4b022e886e63644a83cf02e60129601f009e917395c5cba4394d74b370c8fe19f36bebaa00dcbaa304facba5ad68e3ce49cb1ceeb6b0eb2658c3cdd4}
\pessHexLine{70d43263d6983675e316cc90cb222237369b15ccc391d27c80690f36fc08131638b698e177b9c30cad85a6d77054c6604387fd484f67af5bd4b04d0b2d888788438361f46343c06d2c61057413e33b8fe21872b082177b4cb053e56bdb73917a2990a345c336e6df86e1fdeed1143cd444a732da8245a99458636105a5c7bdd070353f319f75da497525459ec5c36389c9960980bf2d7146505ff4e9c3d96fa6}
\pessHexLine{bf3bf26a0aebbdd832b7a8cfb601764546626c6ad63d6f0bdb74f9a0dab760ce03f366747de1e2c0d9dabd70c6762f6db646fbaf7e6f9c0cec37cf5e5e713b688fbb96ed0faa84e0c3a5706b2b7555410753e767873e6e50f34cc88dc39c88d8c1571bfc317a0de2f2030becffb1b0ba676f02aefef765c6a8cfc14e72f91a67bbdb4aec8e79aff8efe63daf301b53987dc9f7fa7ca0f0c7c5ee19d295bc770c}
\pessHexLine{fbde75cf775153a35d6cf1c436af9647d8aeb92ce5c518cbd6b569ef8fffc0b74f4d0df64ecb42e34cbe0459913e3ee471042dda4d1d4f616237dbf45417962af2869b43ce0891e364df8e161d8b70c27b38133d9de7e5fa888f45dabf7ae8adfa10346fb27e983cb43572336ebe9706819bba449efbbb8d9a038809ef82f2b4bb7bf56a7dc3c50eafb685be5d6a2464775fd20b8b3ea84e34ba94892c4a1ac2}
\pessHexLine{1e7d2a774dca6f5e74188c1837221a1dd4bca973803f6a74e9a361f75fdcb54f5bfa3c1e71ab18dd161946fc630f0f5c9538dca22ce18ce096aba7f943ecb19062e4dbca188d6ddd3c887170a2dee8f8ce2171a0ba11a2c480a967a0651f176566bc66520dc74325ee79a6f7bddaf54e244099ba898afb22a8552a70c61011af703b9839f2416c117a0e512dd79b067e6a83db36fcef911b437ab5e86f69bdf3}
\pessHexLine{fa64d4231a8f023d71ec226cc3d1eb7ecb65b87144dfa21820fcb1a21b1b6e1b125cca04b7b7a1e00680f7b0689ba135c59050ec8681366c93776d65b5cdcd9127eeaea4c0ae022609957de83f64fe0d504b0304140000000800000021009023d827050900000b1900002b000000416e616c797369732f46696e6974654162656c69616e436f6c6c6973696f6e417474656d70742e6c65616ec5585f6fdcc611}
\pessHexLine{7fe7a7980628404a0c2dabce8b50b5906cb70920c78ece898d0a2ab177dc3bae4c72a9dde5fdb16b20088ac27d2a5aa0ed539097026d3f41fbdc7e137d92ceec72c93bde49b18100356c1fb93b333bf39bbf4b51d6521938a958b1d24227bf109530fc64cc0bc1aa87b2288416121fb409c47b918e2639cf9a827bf2678f47a3e4d3d55889ecf1924f1a83344170efe31fc109949ce946f10c0c53336e608a42}
\pessHexLine{e402dfc72b303907b390a03953285227f01c571acd661c149f48950586bde2da12966c29caa60439e7ca2ed439aa386105183179859227b91413245e08938b0a983fbae495490292ac516695b5c7a1c0159ec58155ab5ecba950da90888a6bd4e7e37b41c54aae6b36e1ceccdd8804b2e615e809fe64702a664f6bae98914abb8d0da6c74bd452c340109f4ec544a0aa3aa864359165dd18362eacd2a63be161}
\pessHexLine{c1b4353ad0dca4b2a61d42e65334c98c39331a1e7c72807f06fbe77cf288d7268707b417cc991256f89b5750c211dcfcf6cf6f21bcc627d40a5ec1cdeffe446b115cdcbcfb1aae62f89cff8a2b492457d165cf1e662d4bd9b3848c04229b88ed16d288c86eff52c9a686eb680726cf64b1aa6429d09b1bebe75ccb464df848bce603c4849a34c2bc1099c977a17cce32b17ca6e44cb152c3170dab4c533e6359}
\pessHexLine{c6fb18f5cb237b462b1146363cfa40de963d6ac6a5d0e4f79d3a8d5859175c0585a4e8aca461f6b08fce6ebef9fa2338fe1914bc9aa12fae21dba279e269c29b777f400809bc2da2479ee89198097479d67be4a245de3b8cf82f9d0983048547bcd2fc54b40f27c54c2acc9cf28c2d00711bb3b1c0d8c6dc7a282ba364011dc5430c4ea9c53a825f56622a1502596076bae3da9d13c44260683bd51db6e75c54}
\pessHexLine{195f6ed9f595b76bce8a8643066c8be40b4f82c09b55cd93095319845d680de99f7bfaa72e17420f19fcf7af1d7c5110647cda1581175ccc7203e10a03d90b8670cc2a7c6fc59007706d892beef1e83800f4ab015b108f8e21b426be40bc20ac9a72cc95a86678142ce3f0e08812e34114218f9882e15872aec95c58011d63656089ab701f2812fe08579852efc868cceb44b10a2b64e8ead843563b1d6220c7}
\pessHexLine{147c9954e48a6b0867ccf0cf0c5522d4596f1c71650f8922b867cf00d814868bbcc0da78e090a999504ffa6a3a80e6082866086958e45c71645e38082521513283d556daba6c0ffb0dfaa7e236c8b1fabb9080f02b8be32a4a5a5ea269c9b52c39bc2686818bbc4556deebe43eecdd46113a19c9fd08ff3bec344c91b3e233a7e87865cf9b308d5d64a7be7cc926e62eadbdbc74a8b947193b26c8aa58c1c5a6}
\pessHexLine{a23105418a2d0ffb9e89c971a9e83c77d972b7c77bce94dcd25948e6a369586afff2eff751d12112225b4c6c518f89c62edbc3c1ea1ad57d7c9d180c3b0de99db291758da90d575c44cbaa9902352decb6a08a82b8a46b80bfde05b867f8bf2099e855590641adc41ca550424a8c7fd03810a40546fc9b130cfde75884dec2455b8ee0e412de34306f73e2e4adcbe0bc6d89cb181a1fdf4b388679f74259d4d0}
\pessHexLine{4a87bc43a5e99ee6f824c78661e54054886cda547c698030239c02af2019939677a4eb309dbde1c7b0edda4e1fe7526f7ce09d2883ad8c19ba6fe8bc35d70d34893fd8951fe248aa6424444378ea869e68080d55f1b00ddba612738cdd9a70c67ae9069df0f0d799628b53ea1ba751db88764d06099fd330d7ea720a570936b508f6add6877b3b0fa9371b0cb5287be6a0d0d3a9ed925ceb1c355a5b2787f61c}
\pessHexLine{67ec42a8ef33f636edaf9bb158d37e1f86fab64a9df6542bb4ce4ee73967d90b1cde81061ea7c924a7e9ff7655e04b3bf4fbf631f163eed35a53006e4b05a8300ce6fcb14319699c67bdc2366227446135c47d0746bf6ff5a238ed953a827e3ab2edcc42d4ad25a558e2781fde31f325dafdfa73d05072ecca877e2f0b6f072584b764220ede9710b6a0752a638dee721c154f6563f092b0a17f4806f9b39396}
\pessHexLine{e0d81e8d3bcf10559fd81f66852f026a011728281e60d2aa4229b996dc9bc6b634f1b03ac5ad62979d479e0b6a4c679d5543ff6398d9d166edd2406b877b2e24cf448953fc59e4c58dece56d439e8dee01bbbde3b5bc5b81bc097c8d9c28ed543638e3659dca37effebebee6cef5c8e56c8e2d648d4bc9850f4dbc0abb3a36a6bd544e7f8c7566cfcff4a95dddbf7f10793172fdf0753d6f91f513ac374369d1}
\pessHexLine{5e68f0ffa8ef2a37dffd43cf623dbef9ee9f24e8b6ca5077b0a5aabd9de90d21b3d88b70fe487b0e4a6d2cdd463513bc1ce3db7ffeb5adaddc0ff56cff706f6695db45a1c7fbe37d19ed68cd4d9dd2adf6e576637e490945e5f2085eae5d568d8d8a6ff129a7c703b8f9fddfc044ae6ddb23fbd6edf8974796ded151ca6d9572223b22f16b946d6bf99c19bcb160532b7852d6aaeb35ade2542b963862618127}
\pessHexLine{4af4d6b49052794d965114b56398956437892f478db7ae3ecaf8bbcf396745a2aff1528161158674c7ecf51b14157bd246d3c8a92d1dfcf4892b1bf99882cfde46660dd7da7f0b02b77fe490db2843189aaf6cb822563e57ce9c0edf467b56cd88926707abcda196b74ba933cb70d0b1907bf2d809ef59dd67a41c01a3b04708d0aa63e4f209d9076c21e35cf890450c394db929a0ddf9d8a71cf58e3b92a2cb}
\pessHexLine{84ae5a171272d1714b49d175dfc68235988459b710e6e867f28e8b089fc06929b3946205e33d978b96f9708f70a62cc7916ac6a2ae2660c9b6fabb400a7fc099c5b965abe20e1d488abbcf027361562d9753836e7a04e05594dcf7f15b3605d94d3f72dade4970618ae676e1ea81d9054a2ea2ad337b34465bb3ce06323fe0a0e5c0d9e83cdf838c57a1bbcab4dc3ef506c7bc0f66ad20784fec5c40d940da19}
\pessHexLine{53bb81557c2a30c130617e9ec6f897ac48db291fb3c7d56a772970d7389c5fec778ae12093e32d3c596051e8eb633abc183896d88e8596d68eff3aa6b2c7b22c7dcd958cbb6a8a2bfd0bc2d3bfc8293e5eaedd4943e2466cf007c21ecc360d95fbf2d3b1fbeb7c645338f20e5b9341797757308facb91650fa2c935674b986f0c0da8ea6e3cddb17f5945f0f6168cbe5075a4a9f9ab6ddb1e13fb2d5bbadf3d4}
\pessHexLine{e6888c7aaff9c635610fbf337e1dae7558490a1e73106f44111e16d94f2f16c25b1bdfce6c205d964e6697a3385768271303360d025e65f4efcecff4ff03504b0304140000000800000021002e5bdde41a080000e31300002d000000416e616c797369732f46696e6974654162656c69616e436f6c6c6973696f6e4365727469666965642e6c65616eb5585b6f1c49157e9f5f715809a9dbee74e2f122212f01}
\pessHexLine{e5e2c40fb31b6fc60189c8b46a7a6aa62beeae6a5775fb8690227685b24f48488827b43c200112efbc2fffc4bf84ef54df66c6e3ddbc10c733dd55e756dfb99655511a5bd1132df26ba75cfc426955c92733992ba19f993c574e193d31a61c8d1e3ef8113d33168bc25ed338de27a3495e95b94a55454a977545a0af5c4c4ff29cacac6aabe59c5263ec5c69514937527a2eafa8ca2419ab9658cc3b96a7a6ca}
\pessHexLine{68666a0dd2259526bfd6a650227724ac24e62b253e7435320b2f40d7c54c5ac25b7a9dc2065a88b432d6457e97a562a550f935093df76bb53ed3e65293ab6d99d7d0f9e0e1488b42ba52a4928e0fa7d37bce3f32d04d2ec5d79c9eaae5ab525ac1ba9a8d35a6c3ab543a471b82e462019460bd1b69a35353002c31cb25399956bd8667b9704ea5221f395925a6e41d2ac4d59114b69a495139faf4278ff06f63}
\pessHexLine{ffb54c9fcb12f87dca7ba30b619517fedb332ae8806ebffef3ef2838c713aca233bafdc39f782da4b7b71fded3bb88be90bf96d630c9bbf074600fe62d4b31b0048205824d457e0b342af4db2fada94b3a0fb76072dc7b737dfdb574a6b6a99caa1bd9b01d5dcfac9a1f5ec9b4f6877b2eb5934f55fbf0245f226caaac98884bfab216baaa8b375a2d8c2da626bf9076941ba047da54c2b37ff2cbdbdfbfff84}
\pessHexLine{1eff9c2e445e4b9a93b843f2654702d3aaeb52c6a9b0730afae36cd27fded107b71ffe081818803b44938e28977a09c79cd37c349acb05fc5dd5e54415c89860d2f826a483c734d909c63b93dd71b83bd9ddc74330d9dd0b7f33f63ca9d115a79db44f1542608defa73b1d25f2f3011d5bb950570855a1235afa2320f9a48d20a454885e53579ca7c8278538f5a99123bb3b1d3e277a3ba1e78d134b499799b4}
\pessHexLine{7244947601faaa74ac3d6045409531a4228cc7b48bf8daa5fd9d029f01a3d0184784e45417d21f008c1b4762c2d108396aac2c1addc9a5b16714646c8417ff3362e4716868f5c601d330f654b7dffc7d155896c64a66d7d09b890b4919a741e1e9864dd48385c9e7ad8b3e2353c8a5e839cec071f6911c4e15c059a3d4bcf57879ab226f51c4082556ba3aaf00544281f747521a87e0a2ac8cbe10552ce6f3e4}
\pessHexLine{0629180da73885dc25605ada2670a4cf09b91d91216182574d55089ea3bc02d939fdf72fd43d871c32909bcb8a241fc965164591918425ed86b3296fc1e4caaab49a7079f614023c0138943e4b5c29d3962d8cf73ace0a67f7eef521750e7a16162c6b54c4699ac979cd55a5491bd4f4300463d070c58528b9bab6f6f32b05b95a54c742d94e5318c6a5f57d80de9eae86c1103b2d4c491be7dbe3a7c3b23915}
\pessHexLine{1fa1257f3cb4a56eaf0fa4d6f72d2f16e6bddbf1622fe96def85cecad68a68d8684ed9ad334ced33bbdb2ef2e120438624abcdf0008d123d1248c17327aa9028c6ffe8d7569260757923dbd653835f8d965e4befca09af768d20f16d990d4471d1d0f8ed3f7f9144feffedb7ffc2fa77ff012c48f0a67f2766f1630a022e663bc1fef8d14ee61dbd8de89eaa771f795fecb6383c6f6aea5d7f0727346d0a66df}
\pessHexLine{c5201e8197555d2be31ea87caebff3341db4cdda09ba22a8dd7dd4006fea27886671cae4075e85f70407f59d80f3dbb0210836ebd62ef4f18347a6a99f076c333efe1aeebc96228fdd3946363e632f664b39dd9dfaafb0f7f6ff21e97d00a118b6529966e8778df021c67cb08b3c1feac25a298c2b2bb4dbae6b1cefc5b90c3b71009cb378cf43e2315f8785b5f9150e6b842f6fc44569294009f7419514669e}
\pessHexLine{a40223e2aa09df1fe18a2126e5214f33a1d1163bf735ad0811a9df385efdd8f217c6b56faf78f42d633850e2d57051191a4ad22af01d838d4fd0364e3da187e585efc8fd662e9b33af74d3164f066fb3870eaa3702321c14bcf40ab2780f0677ee2aea9c21c6d716d5c8b0043f8889b00f557646e251efcd61b7c0030a0382aaaeefbc37ac289ce8af01774ae8c317052f3a231a03502392d6e328e2d03d1884}
\pessHexLine{995bcb252521c70ebae0cbd6fe449e7be12b0d7c15dc0169881f5ecc028f2baf5a365e40e02eefc68a87ee88a1cb3890dbd5a6b621ce30be271c162cae39586b3d901bcac41132a03d2c0a510f6ab7b6c29ccb45c31b46ad68c66391d3513cde1acb8d255e048f201edaa497cc368f79c2f5e3e5096e518514b840c9ae13f2b0d15cf51c559786e66ab1c0b0a8aba19536574344552e5d34bac4008fb2523773}
\pessHexLine{3b21f85cf500404aae3efe3ad0947c3f9b6a83e69535f29a0b9348f97ee5e7d4a155b6f7b4043db734385c5b7f6f3f7c4577aa7fd4b7c593b52639e5b71670aef31f757952ab9727159e6ebb33b532e923ee4e6dffda7e1341471b6e1c512f95cbf72187d7669319f48e7d763fdc6ff2bbf608d26137f40cc726ae4eefe906266c1b1f23faeedfc10d42f8f69bbfd10dc282e1eb2f56c43b8fd7dec7fe74bd70}
\pessHexLine{ea75c697b2c95087119a6e42f03d0ad70c398c7f85aae47d83f03fe11cef1acb9d56186cc72b5c97c827cb220a0edba29b85f1ca9da4e9dcab5ad698698d0ff12ed026e6b877a39239b6de63b14ae3a31536b6db5d17363366e5c4b7511acd9091ebd7a1d5616f8dfc249a555156b50c525fc81c3766b26b44d368e6a2cc6d12f5e3dd78adc52d6a4d9a2fa92b255ffb0144f3f4a1317a443dcdc688a1315fe8}
\pessHexLine{26087f78164c7767154b5c1f2821febe416fb63b73bcd7d4294e44649776d510d943555d1f00fbb19df31e1196b98ef8d80fba6d4d4ae0382bd36a3559d6e7f98d410005d863a1180baca2228f9b46b8e73b813cf71738ee4138df8daf083dc9383a6aca2820ea51e2e6be7e5b39fdac45e2d84f573f44832b3fea1dff7eefdfaefe07504b0304140000000800000021007c7f7cfff0050000da0f00002c0000}
\pessHexLine{00416e616c797369732f46696e6974654162656c69616e436f6c6c6973696f6e436f6e74726f6c732e6c65616ead57db6edb46107dd7574cf344a232e34bd2384a5cc0b7240f692e369002351c62450ea58dc925bdbbb464270582a228d2a70205fa07fd327f49677645dde5a86865c82239b333676e6797b2a84a6d615f89fcda48133d934a5adcef622e853a2cf35c1a59aa1f84be40dd925ef9cdf1e96974}
\pessHexLine{58169548ec4159ab54e8eb1f4b9dcec85f092baff014854efa2798e5985832d46adddff806f6c18a6e8e1b994684a454569739245227b5b490f431b93060fb08954853a97a6d7763450f844af9ba85c324af534c410b7511c17e9ed3633626341b2caada92502ac8e410d38d814c6d1f0604d144b071bfa5448186d0a387ba3ce65659a10293d04f0a07b2f7ba422d6ca98d17cc2c3a1e26680ccc19c22c9389}
\pessHexLine{44654d4b95cac3e2b8c18c92e10c1de6c2189988bc65d0c665c51228c4f005a5ce765158030f1e6ed2674e7e82c9115614d70396b5ae8496cef8c70b28a003b7bffef53304977445a8e0026e7ffb939f857076fbe5337c68c32bfc0975c92a1fc2f3c9f2201d2d29264b02c10669996c3b11e9c8d0899febb2aee032f4a1f86a1f0f31a91dcaa6fa52a53884b7b550b62ef68b2a979418e1546652762252397c}
\pessHexLine{a3cb9e16c5b2341fc99eb423f99295bee526a19c8d20379132eaf3565e52ae4195d603b87774fbcbe77bb0f73d38eb06d2058dd346c3c7732068502068d4c3a9dc59a17b682959e3bcccdb7ad7d8ba12798d90825850518d8aaa8b2e6a1a00c2344ab0ec294c79d69a2c2c1bc3568a593356063e0e408dfbc1c81bf43754d5f11475e0b56f2bff9c87ca8d5b96d33fdf0d2a844e0be8c31ef6b5b4fd02ad4c46}
\pessHexLine{30a2060efb0a147c0b5b5bb4608f5644c662054144788c85e040da7798446546c5226dc61386f0f4d39466cea31494b99f6e2043011185e9b3e1ce1e23092ef882049b1074af21c544a66466ce8ef7b839f7142f6bcab633cf21eeacb24e82edaf5b9f8f679cd388fae0889c87abddbbe81eaef24f82076bf87704b6bc26ddb2cc51281612b23130694ecb6221e90699a157607914c27733585c27acd47d38a3}
\pessHexLine{bb5aefcefcde0968378447eb02da9d77e4b3ef7a7bf75f797d1cc2ceba5e4977779d343cfe2f69d8a2e6de5a17112b3f5e07122b2ec794960a21f6fc32268fa02bd48441984d79f2819e4685a820ab150c99cd02e63518861131df88a278a73f2c535c61835c8e592c1874f60644b610dc7ef98348dded4013064bd91f3dd8ec3059ed705ab6bd13a968d73d1c9bb92137a7debee3b51db78df9292627ecc139}
\pessHexLine{fee66c66b2bde426da62f4eda5a26d27ba8323a7e7d12f0a1c1b3ce34ebce4ad0046fb474089a7b49c3041a4ec35a47dcb456391877e49b666023b204f3e8c209824d9e728c22b26a0d9b4cc78bf216bbd5ae8f4044d9d933bd5d9dba126604a7b69bac46ab41b1574525b7a92a084b7e888566a2c1cda3829b5762dbcacc63ea019f7acb647071c3e712e4ab8b3ae29306a2b1c1256baec8b2ba4831e6fbb27}
\pessHexLine{a4fe949af73d115ecaba015528ca6dccfb4c4cb394411c469698d7c439fa61618daa1cd07dcc3f5af6fa76bafbdd75ad32268d0193760fa9fee609108bf6841b3987c07005a6bb7316c8e8f4f3868eb4988e8f4891296b9de0912c50f1a133eef2464e7dfa96fa23a4761b61b51c60e349f3716cd48b735e784fd94f53cd5ba8ef1ce2fb97d69b99b661bd8ded451bfc70b226e6634d60fae580b6a3dbdfff86}
\pessHexLine{edf7db30498e57fa7f1239ce249d1583c929a54f5748a7cf2f303fedfc9ca0bf1f01777d4194210c1ad72b039a40f7e8139dae88b988840cbda2c05963e81c687e1b1543301c53b97b58ad4aa2ba4b5d8ba33b1c0a6eef86dea6f21d04291f12e3848689ea3929a6b91907fb9ca1bb719b4c8a1f284aa6f1441142ecfe16f88e7a4ef37810065f8369fefbda90eb2ce72f2d1455955fc3f371311db0175d2ad8}
\pessHexLine{884c38d7c1baacd69d620a9ae4ee626de0e993a6145f35da9e4fc67903f09841dd15226ccf2069cab52ee7326e4a424cebf400ce8ed9f1a4b938049f374e109deb629965fc8d8a4ab3b4b5d8446dcf6a6dcfaee4a94dd5e2098c69f90d45c9ebdbf4921bd32b6199b82b7a6d2cdc458e997577b415a04af97be7ebeb3f504b0304140000000800000021006c1e6c9c2a0700006313000028000000416e616c79}
\pessHexLine{7369732f46696e6974654162656c69616e436f6c6c6973696f6e436f73742e6c65616e8d584b6f234510becfaf285642cc788c59c7c94a0405b42f760f6637c48745ac16ab3dd31e7732d33de96ec70908698556084e48481c111724e01770e7a7f89750d5f3f663b38992787aaaabbe7a7d5d1d91e54a5bb82f597a6384197c2ea4b0fcfe8ca782c9872a4d85114abe10b15d184fbc93f0e98219ee791f7df8}
\pessHexLine{1edc8f22b59416e64a835d7090cc8a2b0e318f54cc75dfadd9958258182b64642152d26a95c24ae9d8f4bd48e5829b3e4429677299039331689e7366397d98a73cb268d18092c0c00899a41c0c673a5ac002752a7d33800f3ff224cbb8c959c4e1f4f164b207b7a7722ec1a04d54fe4024cf73ae19aa30c58bcea6c7d71137063614f1f95c44824b6b3ca964a4b27c69d9cc4172380b450f53668c8858ea196e}
\pessHexLine{a72aa73790b1eba788dbced03703874777f16be3fd198f1ef1dc2ee090de79574c0ba7fcbb0bc8e018d66f7efb1efc4bfc84a8e002d63ffe4a6b01bc5cfff41acefbf08c7fcdb52291f3e055b3dd8fcb2d59b3c567a410b789be7b85322270af9f688579b80c76c4e454a537526582a5ddf5336ed452477c22bee51b11133a5a0a5b56d7b6c633168beb53ad12cd32035f2e99b4cbec94c5318f1f5ff368e922}
\pessHexLine{532e4f9c8d52234c5c0dd4423b744f96b34c18cafb4e4c1396e529d75eaa3051209565ced89df1fa87d777e0e45348b94c301797106fc97c51c9f8eb9f7ec11052f0b6841e55428f442230e57193919765e4ab84d1fe57850b2fb02fee6b611719b7222a5d8767aead5cdf3dc1d668e5d6329d708bc9acf206fe8c497c7e5e94955f590f02cf8bf9bc6ac067d89f06fc715157011c9fc0a8a7d5ea01098fc361}
\pessHexLine{7838eaf9ade7e09b83de70e879987ebbbbe040480fdb5d699e5546a6332487d8c0b107f8e5e784bf4a600c883318f02beca687cad841c4740ceb9fff84839e3f3ce875705252c283201c62cdfee594e58b1bd7620e9f1f2d7874f110454bb530749a5a1e9182d10ea543f27c76833a170c896b25625af057ae6229f9c1e0c07d0f5144cd2cc36659fff177c4fbd16cfdc73f247c21a28bc2d31d403041392aa9}
\pessHexLine{f44f30de5b420363796ee004860e8d9ea728ae57f072f20a1852268768862b4b3957690c9d28b61d42117ecd90631dbe81d50c79d39fdd408252890e10f1f622fa50d485bae27ac1594c05b851179810aa806e3db84d047c2ca8243a3b7083a6cea65a7d5004a6de1a8494dd5cf3b8cc02e6350811bbbf2bef2ee9b4e5e86ed77c38ba1b841dcce302111d023b20393cb87b079c71abee471d64c302d8a823b0}
\pessHexLine{01d0a1bbb701ee703736c7593be355ef861046a35e13d771911d4db0a94d501c2155017e4cdd83cd1dfa041bfbc1d69581a58b2766410f9b6d56b8757b3b8605ef145c7b569fc683e6602e0110d76d788c2b2da79d730e7a9508423d4f59e23eb6c186b7b576e808600f34ac7f5c765b6f05e5e2e99f7712b147edac56e89f532b34f9684327805e4d82859169de9c9ac7e0ca0fa78f762920a535eb4df956bc}
\pessHexLine{94a2de313d55a45f704dc528b6a5b5aa22b7b52403273c55f3f7a9c1b038efd65c245b3bfdf91227233aad64713054aa4c10ec53e75b8a04fe0a8f8e3eeeb9273c24b05b6c7814d456f29695a6b7f6a81c6fab1b86e39eff7181bcd11ab5b4761a728fe291534c679aadceb25a976ae9ea94cb3e5d351f92ae5a4db2339cfb78f0d6b81217caf0a0671b0bb3fd16b699ed760355fe4668c7228b158fb535e2a0}
\pessHexLine{76c5d694b4b7bafca4e076c7e8159d7718dcd6cc4d663071c6ea658423383efdf7ef2e9d08afa0c3608fc82c745583c4edcc8cdce7a8a6655bd171b0d598e570e208c0cdc0252be0814d9d4ef12be696165b6c763b9c0fae587abc7ef37be0268e765f13dbf4ce384b07e6122f55be4f63e331514d295f8e322d86dc52ef74369c402a6b6268a69194f7a7f82d57f8cbaccab1a41961eae1e603f434733adb73}
\pessHexLine{1109a7ed79a11c344a994f40653c6141c7a24efaba9a7f5c0156d18c614a76e4aa233e4ffaf34a9c48bf926efbdb9daf9266beda18262f8b83a02ed3c40d6cef785295739acb6fe17199e2855a21720a4d77d4703322d52c3433536d7af636d3cd49f42e46ef6ddb3cdc61126fac98c3fda74f5130cdf4d0ae1768125b6daf25ddebc2169dd17c2e24a73c7c36ed3705d12ad4a6263f29b7d12059112aeec531}
\pessHexLine{77d8b4c55bba00d1b9b7b8698a671b090db25cbb4274cd3ecd543c8d181dd5c57d63902bacd32fe94ad39c07eebf1068d4770d190edb7d46378151efed18ca0839654f69a1248988e5d56cffd5f1894ba113a4f13ca6abd594062537a73f752f0a82a2a2181068f4c9b9733e10666c83aacb9eb6da2d1592d18dcf79437a1bbee9d76af04edc3c64cb142a47f1e258d58626c23ed9b6ed16700fc5b7f833b770}
\pessHexLine{006655339c7ffbe0b31150ffa073b7726f093fcbf3f4067c844bd6f00fd0689a57ee9608d47c5ae65b8b64d10e975452f204a601555150c4da6fb09789de7211fb2270c1c4da10e888b0375bcf4119fd29bf6c6e532dc2c6c57c6916aed6281342269ec771d2c29fb7fe5be97f504b0304140000000800000021003aa8cf23c90a0000112600002d000000416e616c797369732f46696e6974654162656c6961}
\pessHexLine{6e436f6c6c6973696f6e4576616c7561746f722e6c65616eed5acb6ee4c615ddf757541601488b438f6504708428c6783c8e034c668c9181001e74881259dd5d6dbec447ab25c780111886b37212c0c8d259cc22f982ec933fd197e4dc5b45b2d8ddea9685c90b09e621b25ef77defb945e9ac2caa463cca657a55eb3afc40e7ba518fce55aa65feb848535deb227f8ab14aa613bd6ff5fb7aae9b8faa625ec9}
\pessHexLine{6c3279f3c10fc4e3222bdb468966a1c4bc2ada52d46d26125da9b849af4491f34c5161234e14a0d588b828aa04af8daac3c913192f445db455acccacae451dcb3c5789903586982da1f3baa9dab801a722918d14e76a56544c77329cc7c47140a59236c6015991b4692174538be232c7212b59418c46cc64dc1455281ebc39c965a6ea5282fc474fcece6ed1ce6452942a0763f89188f7f4fc7909b670446d26}
\pessHexLine{5ec84bab167afc25f8795a5caa4ae773f1accdf0109fc999fab822321b14d46ca663adf2a69ed4aa898a9265cce4fa4325abe65c4930ffce8f1e3e7cb831fd42c5efabb25988b7313999b064e7a9129f7d2a3271226ebefcf673e15de009f4c4a7e2e6ab3fd0982f5ede7cfd855806e299fa4455052d59fad361bb97d82dd9b0c5937420b6e980a7b046fb3cfd3336f9853f99246a262044a5552dbc6547167b}
\pessHexLine{75779e8f87a76461efe6cb57e2ef7fc4d9af30763a11c2a3f170a6f317329f2b73be1f66b214b336176b71fa53e1adc3954c03e2456364e9d32be8c201e00759473bc268ab6ee5c05bdb6743429c8038c87b1de717025e27969863ea1e91af8a4b6240cf2c0f27ccf7298d876f9103f292f058a8b456e22118272f3ce593c5985f482bceaf305323cc101c8890979674c02a00d108ffa658525dc2545ffd8e87}
\pessHexLine{8bd90779a42e68caac03858806bb851009dec1c35856c3ef60ca35cdfeedaf4ccc3c69d02ac49588c4627dc50c2ee44a895c412bae7037bffd93b8ea18261d28d200f684f55596090fe442b586257f9e1373cf6413e97c194226e5fb7c2e0bf832572e0bec23609124183b49e718d64ae4599fe59d13d39b3778243de5fef0c84fefb53a4df08c1110fcb578390d22fc91714c8c87658b5481179ed32727bac6}
\pessHexLine{64a5e67601739caa46d48d2a49649b75ce9087c40edf101ef6d24f73a4e07da12c910912e1f5122e291579bd0793d26259374f9f98f57191a890228e0e5bc31979b452759b368e63934d2931ee76ed7a4377bea3383ed80d66ab3a8fa43eb16f260056ddbb0dfa57365436831ec39c7dfb9955af8b53daa14d58dab8229556101f1aed95d26b91b2f4bcd72096198528f2ba15bf1b55e0e0152d3b82b07d4ad0}
\pessHexLine{9c1238b698aa8d2ff65e137f5da4e93cb1650314e72a27bbea6b4accb9b8d4cd825d22d7291d689cb6633560a762df096c7267eea6bc252ef21ad471a85ebc0e17e2406ca4e690c391f7f31b785fbfc468d2eff210a732569b2b4c54566aa6d7220cfdb0a924643206ae6c1c2743a6920df33784b7c95f1bea325130525864c7fa0c47ba1bf218bd4d8d1320931189c02a2f222060dc3e60ae74304af301a51f}
\pessHexLine{992491aceb229e12227920a8f8c2b2092a23745b64c0008434845aa9eacac113895a070c4ec85b0c9a98306e206709844428d36c59d4bad1b04da257ba2e2a818598902e8c3138a2c86306435c4639d5c53295d563c9fee065476ff96f787d3a47d10ccbaa488e9ca1845df7e8186823d3cdee4a0dce87d4c004a2182a5554e90782e4683dcd9bafbfc131b4fb08cfbf871629948f8ec7d5e865bfdb988698e3}
\pessHexLine{1ab35971b60535da2621471c401a7dadbeb73833826bdeb5c96208149c2cae51925e8de5a3aa71a6e7c0896471e036da6538e159effac4020c23249c10ee4a87438e08667b745e47a98a4a9477effce47417ef3e423aaa66e4f36a0dc828165d90a0e4856913d1a2a856e94c443e62f2ae925632d16b221e13c818212498665bd65e08ce1205d7eb6e215974098b2e6951870318001001726e0efd258a3e829f}
\pessHexLine{f8be065391817a4bcae87653a6b2a8cdf50abe6151c5c8bf28448b4ccde56452567a250de867710c9a6665c26910411bc51df25b56bf81f35d8071467dac4345d6485649cf06fb1da2cee679c3352b32a4512853dbdcd4edc0eec87a6b0421b0654b24c8b9cd36b9f479d152cd766beaeeba6791a2899fadc2e31fb21939f1fecd3419759e10b0ae1ae8aa31ba12c28178ae5dad86b60e8d52526ee7aedb16ba}
\pessHexLine{609d8c32b94381727213d881585609ab91069aab529911c0f520afb3366564daa653aa108bdb5c67237e3880682f58a21f681017d4197452fb36c44852a015001bb3d3e2753b47b9dfec74ead7ae3932ff1d93500fb76a746cff4d686be8304769700ff2f21928e0d4fb8025d4e19596e93f050c1d84179b4d7548c6b238c36209c01ae4c99beffe3c02136cd4c8fe7997fe0660d9bcda3c79578884f8b9f9ee}
\pessHexLine{2f4c0c1d0e39bdc128538bb88cc7bb458d24eecd062fe6475d3f752375541a684397edfaf68dfa5124364ba5380762ca49ce967a9a590a9e48e5066c21ff0170516336ecd8cd576b786aefc44f9f4aa9fa9bcb163712187ff7fe5f7695fcc46dd34c5a03dbf9d17110b2a37821a71d5162533782909484d52a0a4c86c167940fb8034df1060ab43aa19a18f97ed08f7b39b00fd9672bed1b7e6d377598eb5dd1}
\pessHexLine{6a8b81959c3696fea87dd998723a191af9a1284dc859e465168f3073f0bcb4cd0677cdce15979b910e679f1d3aa7c02408402c98a0529419bde7a5d5ff43ec7a5e9a6cc5516cdaa9ad44b2716b43d72b7d6fe6342d446bdcb45066e351a31790e137a781ee9f073df61d0e57ae1de5bccdedb5dfae46796f51b78579bb880e9efbc92f8ac49216a7e32bbc27eb58d57568889266d6068b39d0fad6f5815bd619}
\pessHexLine{a14e87ce7f30fa0e89ee5078b61dd788fb5a1b7bc7333bbfc0bec33dbde71d54e2d0d2f7eafc5ebecbc08b8868aa622ad940da835f76417bd0691d5574b0ec4ea542f7ecc4c09b8d4a6c3c8d2e765e4758314b4e68a10bda90d287661d9dfceb42dc5c70140d471527f39ea91d4c3a017fda07e8aefb9e6ffdb187989093037a08e8f06070167b7560f32bcf12560c0edeb506042c496002df53d15293d5d973}
\pessHexLine{0ca487983878294260215e985befdb729daba9438af3f71cd3eb33b220ddad84019b86b4b099473b5f58079404b9b780688fa108be7fb1cf515624bb73d7168efeb7a6ae5b50f2ee34b60590ff136be7ffd3dc9dd21cf375412876b890d86ad86f69943b296d86d9d9e076c0baeb3fa9ab2d66749381d3663b7a5b6a6cf9a263dcdcdeb3bded046c9c7b38a7eb2029587a3f3ceed75ed255e9094f7212fd8977}
\pessHexLine{cc3f7fd547061d76d118d210c3b842595cda8b33c3c1cd6fbe20d5a0198875a27ae9cee98e89981b52dc2dc1e758cfc580a381bdc9110a102b9bd4f6b58607fbc6a16b843cb6c30d36ae046e7760d3468e1c2f7837324de2ff50f9b3ed4caf6410a3e79ea65a37507754a449f7481d5bd0542d4c0123e15f442fa6240d9747b0caa65f47ec29f616af2f547e00ebf11eaa4a1131bd7185b8f403f67eb20d7d34}
\pessHexLine{f898be03a854c594b49c5a001be804498b09f2c70299e13fbe767ec0e15391f1f903c0d05ff21e7b8fed3621ab8d46e2c005f66a1bff9a4bec4d2df0c23ef5728673b3cded5793f74c65d1eb4f60bd9157db9797fb9332e5b47b5cee35aaac5ff7ed5ed74f1ebc720b0df953f1e337baaf9ac9fd3f5b9a0f14bb6fe1eefca18e39ead2a45e8c3fc1f16430fa4d8554e5f366c169c25add1deeb2e2be6f7e4177}
\pessHexLine{050c4f98ded5822eaedc32e11dae438c81f6a13dd7365b9fe6dedef51b1c87e0fe48b543261ee6f96bcd78b951ea86bf0636b3eec8d5ced79909d5cb7dbfcbf40f504b0304140000000800000021004c66f9e9f5080000f320000028000000416e616c797369732f46696e6974654162656c69616e436f6c6c6973696f6e466c61672e6c65616ed559dd6ee4b615be9fa738bd9376b58a9d6281d6a953ec3a4e}
\pessHexLine{1b60eb0dd6010ac4980a1c8933c3b14692456a3c6e52a01745e0de162d7a999b05da3e41efdb37f193f41c92a27eacf1ccd81b20ddc5623524cf0fcff9ce0f49b12cf252c1ab8ca53752c8f0739109c55f4d782a587692a7a99022cf4e572cad98cacbd1e8a3173f81d3358b15f0ab8aa542ddc0b5507350730e8a9533ae20cf202fc54c204f407a05224b44cc6508a72b5ede80e2528d24e71218485eb09229}
\pessHexLine{9ede40c9932ae609cccabc2a20cef33241168a87f015f2464a3115388d4362c521cdaf71249b8dc4b248f992674a6a1da65aec346533a824ce032b51bd25572286197243a11932c951d9494a6cf2cbaa08e1c547a38c2db92c58cce1cbd3f3f30d96188df282672063fc2f81d762f6b6e02559469a8977ecfacb329f956c499fbfc53dbcb18ac259b5c48ff89c4df9572589e949e0d3a988056d6494e5599c2f}
\pessHexLine{8bcae82879ac48b4167092322945cc52b4a08af2826660c9d6bfe6ac5413ced00c3f7b797070d09b7ec7e3cf78817efa294e8e462bb48ae6fdcd252ce108eefef4b73f8077855fa8145cc2dd777fa1311f2eee6eff088b00cef8d7bccc69c9c21f37e45e6249960d89c788219289404fe11ae1ebe95f69cf5ee1128b942337341a257c8a8aaa787ee23c0fdea2d6c8876f32a767c9671db1f49591e038b6e3f8}
\pessHexLine{eb085e57224557eb81a3e311408a2257f8d902175c4182305c20fa667685a2159a36e44ba1c07b5b84719e218e6bb5177e88018112de16b00af34af996945f11ad0e0c723d78283a8c99546f4e412193848768b455587259a5cac731f365c98b92af445e4962d2a2e4578e7498617b74e546d11a3e29b60a5981c8416d94fb4296f5677ba7e11295110506a35305575a6df1cf68842196977c693c1535768c28}
\pessHexLine{433cc961a82980b7aa7f5b3cbdc755eb013ce170c2540b692b230591764c1442bb0851a0d99271cb8a50700f62c6ffb563090664384d8514c6989cbcbdd2bf8d2d50869876e3f7748d194e86c60cc4720d8b63c716cd962107da2f4f258703526572836224e62fcc9868f28b9e6a81f18cf15360b38ad625b2638deb8cf903442acd075afd0e05fa732ad6818666748d222cc53d0fb6e201155e035939f82253}
\pessHexLine{613e3d632a12d9628cdce70c533012205435fa1eb6830997e37efcdc7df757ad286cb724123b5bea5006b8fbfe9f5374e91c8e3f85af7f93274440ea51b244e574a6827980b19ecdca57e5cc2dbafbfe5f5dbbd33e6853b2c07206bff8e4533df900d625a6f01f2bd49bf2e25d8b04133e3a1439ec067b5fe3dde4c8bdd0d9af6d2199c8c2944c4be8cb38f9ac6fc641bc4db04928c54a20947f19b57e19d721}
\pessHexLine{5b54a805656284e3fff93794d7703184fb9d603ed606e4bab9c1381749c5a3a9c0824a8b17bbe0dc28d132daa608dd26ca05ca605da4a87b438d9567f147006a3048bfbc7b08749ffaab551b51956fe1621c44f897508af1141655c96d1efc161647470b8993682bbbc02555a978b167562512577cee6d6c21c1a3b016a446abac692a57ef0cfc7d336acbd3e67895ae38f50df77f52a464cf9e72e73265f32b}
\pessHexLine{162bddc7dddddea2273f4ce1c2a6bed27d29e933e319b6c1a9f83d35ba993e1168e864222547ea88e8671069530861ad53dec69a945a2e5400998bf91321a7ab9562a80bd221b7c7210cbc668931b56fcddbf0f306920f84a11faa92e1760c1c846f0893265130a5f53301b231e7caad2d81c92b9405895db0a14b1b36552f0f6aa34d72ac2058e2357e093d3a156c0590a801a41bffbacac30e29b441dedded}
\pessHexLine{3f1c1d8053604fe91aada69ef76c4b5b333b9ddc4488018cb2a928a532b1bda3969a9e3a06c703b1a2ea80df5b5fc7ce048cd627208ee387b29b6d477ed4c96db7b66463a2bbd798ec937d6cf3f0a1b3cace71baad39aa1b01ec8e865bcd2df11ad4597e0e91febb7f3ea2c64a771a8de82fb2a2529b5cdf3df4bf27cb35326bdf1b8e28341131d9b23e912fbb2772594db6d73c8f901d6213f98e65334e3d4f}
\pessHexLine{9dbacf2b34853e01a7f80b960463b42472a59379106acf7af6047fe893380da6803e4c66d7bbafe3cbe95b770d1b2ce0a0a371d3ecb2adb65ed32e195edfbe09ac7d2806eaf596a451a70c5d9fbdc3231da7bd0aedae3bf85ae96e6b50f8e10fe7065d4234c43c514386b0b302d1d0b49285d3dc06d7c52ae8a9ecce9e5a4d9e388d07dabdc72aeee2aa9645b73aa6045255ba851eab7dfa297ff7436f4dd354}
\pessHexLine{302c085586be8cc4744a8688e75a811ad075ffd7e01a6d1bd13a969a8c15997b8b0fb293ba33ec58ae01a0f58f131bb5f7619226bf0a56818166440cc64331686adb4321b8a1b20c07a4ad23c391b07fdcfc300077d5a0750cde50f59f8c719dfa72bafc1bbce9c53afbc035086656f9b43b5ad372ec7339111aa9c7f0f36766bff9f4f30c3d1eca6af9fcf0f1f76a9a6d7db1d6df64eba6ad21c06623e5ddab}
\pessHexLine{36b3d8ddff8e77356d0bef7a77d62e0f61d8d9e1f0f9e5336fd8180da43550aff3f2f243f489563dd8b77d732a2f249eb1b2999a6f577ca74eef51274dadccd8520fb5858f38897540341c2f8198077ac7c60211491e5b79746e3b632a6449122dabb41ece977cc6ba9076c8e88a0ec8c51df67536205e86cf6854604e215009ec88581653635623b39541d103260555d934c7ae4d4f7d6298b876113b2c4c5a}
\pessHexLine{d242e3d0416623749100fefb77b3a6230cf5a30e32d21de4467253d702d2ec20304a87452e21428d7c7a9c7ca11f0b532c620893faadf0759ea79c6560dfd43498e81530a6d1aa08cc0b669e71b0757322947912ecbcc375bad91351c695504673fbd477a6c58556ea9612549bae33d79440c3246a32c344a8a7f7a2b426cdaf69555767fd9c8afd54db29a67135a908e7db6dac6bf6cfc52ce309310a796636}
\pessHexLine{d6aec20395d35d7f58ae982210afbc94ae0df6fd10f57d23279f612f718c668f45c2b7de1dd8cea4491dcdf5cac8845677c732afca9847c60de6d8d46b3b3ac96ced07bd938149fd66d75141cfcc37e0b531e9df7f5488589aee5f1466daff798590ed57861a865d84f115cfd4498e6920666502777f7e6f2d7ef8f1336ff9cc79e8f9e1f3972f3105b706fcdfe192ed85c77ffe71a7d4b27e62b28a0594cf30}
\pessHexLine{9745185d63f322af55198a9848ab6d37fab8e8c1bc4bff1e7cc1ff1f504b030414000000080000002100112c642d5b0400004c0a000028000000416e616c797369732f46696e6974654162656c69616e436f6c6c6973696f6e4b69636b2e6c65616e9d56cd6edb4610bef329a63752761849692e02144051933840e0ba70d11a0d6c62490ea98dc95d62b9d48fd3003914457a2d50f4050af4117a6fdfc44fd2}
\pessHexLine{d95d929265d74923c326c59dbfef9b6f86e6652595869367a7a7e131d37c89270b56e30ba6d1e33b67df4b95ce14d78b12354fbe6998d04de9790f1f7c0133a8b1c044630ab2d155a321e61a64064c00eb5da0523257ac849c72d4c02029900c2a93cd93642936c0c51b8a43e7c506502432a590a92c1917213c78e80956625db1045d49cfb9e01a6731169c89b92c0a5e73293c59a180b6c05959153ce30901}
\pessHexLine{93fdc3b9493ce72a69a8cc3b71ed3d3d692bdfe74748aab124c02c2e9048484c16af461dc9ca262cd9fa0899d231325dc3e3c743fa78de9248b11e6fcf6002df6e2a7c07af098ca63b383b87b7e4082b3abafee9373a39c61f5049589d835fd1c3ae98159059e0017d7ca29d4e28048ce0fae75fed5d09fffc6e6f5601399a3e4ee0ac3f15f6ee29d7df6142169e976206973cb93c3196feda18073099828f65}
\pessHexLine{4c5da84c6bdb38ebc3e1a11f044138daba51246b3d7bf9c2b1142accbe766af00d49bc30518290f11cfc9bf46e1d6a97278061106aa672d4db0c26bcb9c62cb9ec9ae71b89743e7e5787fbee79b2a42fbbc472e1e9054a85a58d14b56aedd1c25329ad365cbd8a4a62e9adb896f17dcb5a63f58ad77795641975fc39fa8200a62e4a15e292151dad816b24611f0521617f55c75ff58fc6a1b1240ee20df916a8}
\pessHexLine{e1ca12de76c41f4e3ac98bbcc096203bb5300a4cbbc8ab11992cd2be5fb6d2ae423a562b78bded9f39ed188ada1f9f0bfa1a255229127b0beaaaa5c48e15c57d6604937291876ec2ad2bb5f4f0ceaebb0c518a426a3ca7480bb644b8328a2778b7639a96f48d7b34d8d756986252d461cdafb02dcb966c79f07bfaef670b86e4896b96188a44ae668a249b350262983ea13f1717ffbf738183f4e393502b26ea}
\pessHexLine{ad88c28c1535466ba98824afd7a7a52eb2ba27046fcc7437c2ee97f065b724ad9c2875c9d4653fdc26668b9ce50ad1ac910fef49219fa1b629d8d0c67449714e352d3d3b28367ecc05539b5955d1b2b642ef556f5786b3be6b0202587613403c7fccd6b76f88e705af5c35cba09f026673774b21a205c20596288c98fffe8bc65d13e56bd8c0026d362bad2342f2e953d3d709add3e6539c2637d0457cdb31b7}
\pessHexLine{466987a721ae3515062a6bfbe514679aedf7b2b38619ad95a3e006a61d077f7795dd58334e6a9d0ed63beab22eb16c44daf6d2ec9363c3ab18ac0e46075fd260d135b8180f2abbda5ac1ee7499b44444cf65adc38411f2eb5ffe80f1c01f8d07c707e3e080de431ffea497fba6a6976f41136c56fbc85a99148fc86ad4f7b1ebcb74fbaa88cc049b996e31d0b608599a460546ee92114cda51b56e71448620e2}
\pessHexLine{add6aa49b4548e2eb3d24cd1877b6f8ec8565f9f6f653137e9f7b65f8122d78bcf787fedb467af70c5f3857670caa6304fdd25334bd69fef6c07b805fa1edfd19814421c90f62287fc63d9f7c9fc8f926c548ae9a148cdefbdff79fd0b504b030414000000080000002100420b05812a070000cb1600002b000000416e616c797369732f46696e6974654162656c69616e436f6c6c6973696f6e4c6974657261}
\pessHexLine{6c2e6c65616ead584b8fdc4410becfaf286e63d6eb64094162c910f10802294aa26c240ed16ad463f78c5bf1d85ebb3d0f1e120784f68c401c7341027e0177f827fb4bf8aabbc78f19cfec6ec2eccbeeaeaeeaaafafaebaa55f33c2b343d7b7476163c17cbafb3227a22b45ac8c1e0cef13bf458695988844a99c850ab2ca5308b244db382e42a4f54a834a934af3425aad465402f62491795487535a7501561}
\pessHexLine{a5f420cce6b92864494a9714a919d62c958e29af26d080f5910a312bd288441495a4a1439465162aa165048b69a9a1b10c06acbdccaa22949417d9ac10739ed542a525a5199e6359c854931693441e175244d05eeaa2327b0fe8f8ce20157359e6021a8ccf5fa8142e7e32918912e96759023720391864b94c090179e6ccb8d83cce96b250e96c504a3dce721391b9587d2945a12752c0bf0feee2b335fd5c86}
\pessHexLine{9fcb1c1edfbb8fb9415ea8053c633fb342cea914533916392c46f42d16d02b5ad2295dfdf8ebf734ccf1b4d904e63c1a5eb446208b910546e008e6af7efa19eb7ef7e87440f89c41f38b829d5d4253e06c5c78b480e42f9de99cc72effe88c5df022b940fe17d038a2c91a5a912e1b4e2ce13462e83b8ab254d298461f53a9e639bd74fb7316fd5aa9bf9960ade76669a9654e594e0008b0144387d9bad193a5}
\pessHexLine{c9fa86ca7c15fb40d0d800e79cd17b4c8f5622d4d0c09bcba606577a99c162a1424d1696aa04bc4801754565815da512084e2cae4b039a484ec90c320638479bec2472aaa950b3586f528040d1a7954a226483074e4770e7eaf59fe9d17ddf38161887874122cb929af59e99244cb4e7cd54108a529f556168c4ebb7cd8ad61a1c1f1ac26a9040067b695636a3c3f4e8c4f39ac5ade5e6a4d1497bae355b5613}
\pessHexLine{8db0ebaeae7b9ed71d78cf6bcc622ab0d0f0f86303d0167edfbb7afdd7ee8968a766b8a2b589778deae1c929bf1d0f876a4aab076b5e96d209c9a49474d73be2e1f583d5d6b0472362f9d1967c0dec02bb060d257accf888339dcdd7c4c60d59c580aaf981e43f7f3b98c7fe30cdf4184bb2e978262946d63c3f95fc9a688acf9d703581bbeb1ad7375531332a069ba818048e9780e01880075aaf01e27e5e18}
\pessHexLine{36606e2130606e77e77d9f084e6905cf4c2817766684076bb93faead935cebf4a97376e969ee1ee44ae38c8fb324aa9f192b1c48c9a7b90b0dbb03e3a93b447dc1627ee5582d6f1b2d1bab38c1c4999aa532e2ade3ca00cd2f6be3581917fb24ecae7ae9787f0a10cf4eec5a616bb8ef69cecf7e9cf87171de9c20662abe120b35a90c49b73022c003d344cc5a3e8b7956a5ba3e5e7b98eb9edf6508bbca8567}
\pessHexLine{3335072e548e2cb3893ee249bd1d8e63bec2ae6ae9037cd56612bfcb377b28a409c2ee71b9361407ce4e27bcb5221793ee193a2cba394b2e2a0b237184bf2cf5ee663f1d24b41576af3f77820005864062ebb6330e73cb6d5b7cb199c66fd44b852358faf7b7bd4048a4a65772cdfb3173819c43d510662d268c9ae0044b9fe6d0eb5668bed4b1a401bb492ca7f9f123d667e395485b177a66c8c6051af8c5d5}
\pessHexLine{2c43d6e45e7ad2d0d66a24376af799430c802923ead2601dc0edd570888be298d1ba8ba19b06f30094da696ad419255b483a28b9074886a2adf0a8ce8fe168e7eb01a66ed9f36dbe5df5d5069d2b5afdddb3666ffa8e6c5ec8a95af9db9798dfa0c90dd448c686d062687af0912d2bf7246697dedf22338ef2a37d846e61ca9cffaa57c485b997f1afcd768bf8ab748a3bb07d8ebbf9e9e4a4d54070d438d060}
\pessHexLine{4a50f764ed78a309729dc0126d4c22776e9473ffe118dfcca9a64a815ad8dbba4d8d6fae84115b557a2bd9e754b1158aa3be057b13bf59f5aa5d2775986f67d3aede17614c45e6b2c045bd8b5fdd2d46428b80ce42013a4e12d714cc7dd4fa615245dcd8e938c399980a95f01eb86530be2bbd366cc1a266b4441f49f051765a4c34ca17954c4359b70d9b0cb2c9530b43852af314ad35df5f2d387a06840dc1}
\pessHexLine{f05b03cee6a945cda6817a79ee8ff1c55842ff15e45561e8cdcc2118a7a7f85542c040ce89997c30419b8b18a0ebc72656daa215c33513b73d62d51d8e35925b9c6ec62c47f5912bf438723d1c9d6ba8772fcbb29b4595b6bde4ad6f6cd5ba8c30043bc4cbef75cd6b88f568b3cb602e729a42b1e4b837643b9235cdd614eba17b9af7b4d09b4dcc64ca1b53df30e8d2a6af4e55d234d5addd3bd6e45cf7b4d4}
\pessHexLine{7c239b7360d2d3db53efea3ac0ef68adfba8dc5d37bbb7a4cfd9e3f08c7927f60dfedbb7af52cd755fdda8f7e2c170fab57058de1210372677540a6cf5eaf207925797976e1f7e1fdf5fc3f5bd48db61fb5b0302420b259283d9bec5f1be012eb6ee98f62db37b1b774cc04f84dcc6945f87ee56421dcfbb1d9baf87fc6d2f9d37bb596c77688f636c4ea431081459304a0b3f6eabf10c8bb1dc4746ec47f956}
\pessHexLine{64b455de1d0041608d8de8c37737b492c874a6e337c746314dfe371630bb6bd1c06e59686a0ac7045ba5454789df34b19dabdc64c7ba6cf9e189d0dc4b8e4bb4811669d95ccec460c097cfa1ffd9fe07504b030414000000080000002100ccda5686b9060000fe0f000028000000416e616c797369732f46696e6974654162656c69616e436f6c6c6973696f6e4c6f6f702e6c65616e8d574b6fe44410becfaf}
\pessHexLine{28b8600763b2012e818026fb2087b0bb64b2201145568fdd336ed6af74dbc90ccb4a0821144e48488813e28204fc02eef04ff24bf8aadb8f99cc04edae94b1bbabaaabbeaf1e6d9557a5ae695c886c6994091fa942d5723c959912c5fd32cb94516531ae6b9957f568f4f65bafd19382e4a5d44b4a95a94bbd0c083f15950509324d1c4b63664d46460a1da7219da692ae4afd9ca6655324a3187f6b4322cb48}
\pessHexLine{38ab78291232b1c8a409ec730d155389583a1dd2b231d2e0678e13a53621bdf5f6a810b974424f1f4e2677383e2a2b59c0367e123a54f32795d4024e1bb7b1a6f470c1aed32d43723653b192f0795494455ce655538b690607655cf727dccf84310a218c8caca3b2e21dcac5e20820d4532910e4bbefede2dfadfd13193f90559dd2bbbc37ba145a59e32f9e534efb74f3ddcf2fc9bbc013bca2e774f3fd4fbc}
\pessHexLine{e6d3d9cdf537f465408fe51752972cf2a57f3ea87b49ab920f2a9e6083505381dd828cf2edf6c7ba6c2abaf0b760f2b4cc9645992b91adaf9f4853363a9613f595bc8598d271a3eacf5552a7db503e11895a3cd5e55c8bdcd0a78d28ea267f2a9244260f17326e2c32edf2c49ed15aa4894da85e688bed4933cd9561deb7fa34117995493dca4a104545590b7bd8ebc737df7ef33a1d7c48992ce6e0e282920d}
\pessHexLine{994f3a19efe6fa4740c8e06d083de8841ea8b902e5c9c0c8598b7c4718eb9fbb108e9653ad56827f200b230f55fb30cee6a556759a1f8b2b026e533155c8ed5ac5f7cba2d66546bdc47d246769d42a82cf0a352b3580cc50b1eeb876670c2c1452dbb9eeb03d91aa48e46223aecfbab82e45d6484a486c887cda8900f87a59c930163a21af4faddbf2a79dfc13570b5e0719fdfb4b0f9f3f1a257246c72a0797}
\pessHexLine{09bd1823834f611c3521f1384036467ad72a97b6647ec5cb94f5f75de2ef1f8c8864f8397ad0a16d2756f2e6fa0f2c4eb881b855abb26bd799ab34c0216163c45c52ea87b6e64fa4480c1d102ab5ad7e5ac17ca57a0747cf5a3c687c4e2f24cdd6dcf6dae0c7fe4b7a61a876eee37970ffe568846e586a99773084712ab87c538eb68306edc80680d0d3d9cafa0c46bb75368ff87ef89d6a80024ca81743a433}
\pessHexLine{b4ccf28a55206bde848873e280a64bc86a39530550fbedcfdefd5e25baeaa18ddaff382c95e13d4a67e1bdc01eb545cd75ef5e45867b4e033fc147d1cd6f7f4151718e538a27a3721e32d992ce366d05cf98a8105015cf8c0cacadbde02b945a84d6720ef558f008419c900fb5344d0617c37bd8f9e76f920b11d7eee83d8adc9a9e659bd86b5963f0dd897dd1e59c979a1e6db3056d2d2b0c053c17acb5635e}
\pessHexLine{01ed4e65036d1cc558075b44b721dc438b3c2ae6d2253b9c5def36a70235cc7f00d9919bf354a024560f01141676ba552107bb96b8a4712552d0152c62e96b6242b8e85b56dfb720f306df1b20a852ec5aacb413010269909a379cc758be5a657f70619dff732bbb92305bf2e18e8cb03b7d46c01f1cdeadd98c90c07db5e86d87ca4a5c8038234ccdfcdba93a9439f73a1be5d939073ff88f9b484e33a132ee}
\pessHexLine{edd87441f09d6869e50f697f9fa6c68e1daf44425c70efa5437fc89f77f676fda1763debc8d4f843e6f24a543635ae2d688b66c5cb2e2d9d92330dd5b0153ec0b5299549c3d789a9097351a12fd44cb715f5fd3e5b07aa61bfe7ba50193bee805c8fb9f3c7a6a5158ecbc2205ce8afa4003061d7822dadc319d896f2ed0ed0ea1e55eaf8b6f4dd9e43baee061152370bcd052ec3dede8ee7f1c0df6794f679a2}
\pessHexLine{f89666dd14a73c3bbce361b6e0e5cd3d7fc703113b38d4ee1fdfc63fe3ca4753e024d9fd804dfb1b6478b9ccdb1bdae1cdf5f51477e143bc5dd3bcc1b574d271e1946f359475062d5fee2ee3fcb2c9e33c7351fdeaefd8c07db0c87b760cdacd5763b5e787dd6f8f8ab0153c163526bfa9232e35576f799339fc5d26a0a2674d01e201f974d93521cfdb1dc046d3dc7ddf966fd08b428d6d5b8b40210a321981}
\pessHexLine{50f48541c6bddf994fa9b89474b4d2b8d74a8aee06690b44d620116799fd44319d1d02c796c943b0b0b4412079fae34f18dea3768c801a2be47ac9a5aa972b928f5812ce7b1cde82d20547c88617c838461dcf11871995b388d7d1df17ed517de5acd2c3b2033fe882c30bc208b0c054d9c2e15f7ec7d74ebecadd497bf778b4e1f67abaf3c7dd7ab2df9dafde96f46632ba5a7b05325cbe76f41eac969c3b83}
\pessHexLine{39d956459e4b1dce104cb0b5b9cb3b76dd3be24b09c69b1648a98fa2e028dc735926aa0ab3c50358c848c68c99c0376221e79156735c81bc1ee14c8679a531ea9b3c725fbad6b5b4e258d7b16c8f8ae4c5faa5a70564608d591a289ce1316027f0215ac6e77650d961f57f5fc7ff01504b030414000000080000002100ecabcb61a7050000a60d00002a000000416e616c797369732f46696e6974654162656c}
\pessHexLine{69616e436f6c6c6973696f6e4d61726b65722e6c65616e8d57cd6edb4610beeb29a6390464c1306a915e8cba80e39fb64091b8369000350462458ea4b5c925bdbbb428b70582a208d2537fd09ed363fb04bdf751f4249dd925254a960b0bb04dedcecc7ef3cd7cb3b42caa525b3850225f1869e213a9a4c58331e652a8c332cfa591a53ac9c574201f647a2632d93cd0f61c854e6783c1d3271fc0a9c832cc80}
\pessHexLine{7e6b34060d0895812ad52dea12ac981a5078831a0aa1af623800236ed6e620cd202d8b4a685a930aec0c410b75051aa7d258d4118c71526a743b06d392821b773aa442b9a0206d0c4f9e0e9428d0542245383d3e3fbf07f9a0ac508149e94f06cfe5f465855ad8521bbfb1e174dca40c712b104e263295a8ac1950960cbeb6629c3b747675c2612e8c91a9c807066d5256bc43689b2f08bb1da3b0069e7d32a4}
\pessHexLine{cfd6fe19a64758d9193ce3bdc18dd0d205fff60a0ad883e58f7f7c0fc1353d112ab882e5dbdf782d848be5bb377019c10bfc86792793cb70b4760fb2d6a558bb048203929b8cdc16d9c8d06d7faecbba82ebd0a7e28b7ddc605a3b94fefb194a9561035fd742d9ba3828aa5c1231c2996c50e61aeb5497532d8a5d341fc9a9b4edfe0ecf1714f206d7a95cb490bb4c19f5689097c435b59df5001e1d2d7f78f3}
\pessHexLine{08f63f0317dd4076c7e2bcb3f0f93c17d4ee1074e6618f3b2bf4142d91b5e2653bd6ab2ed68dc86b046aef3b26aa33517531462dd594300d329c005ed72267a142d0d0218c3c84bdfd01404ea756f40815c983b945b8e6e0e011b5167939679b33317f5deaccd315d322b2a682b9cca89bc82d842a4ecb0cc92ba05df71c23018660522b908e0a395598719818151b6cf80769493b52118e2f15753d416988fc}
\pessHexLine{9022b6313bd51a3a8be45de7360c6342fa95191fc1d0a73bad85cece58e3c19814bc072f7df3fbbc83cbb65103aff22359a032ab7d22069e9765eef92984a539c051e6d2ce68e13b1e3cc899585da35b306581049396324c2567741973d2cb9ffe84808b024dc80ba1472772662edb89cdd7c629e4411826521b6aecae74c12b176555bb3e363fd9eeb185c663e361478374276db7b472dea25c83eb52be8d3f}
\pessHexLine{72497f4a7aff99c4e394fef871aff5fa7d459a422ebe2b5206e4ccc6aecaebe2652e67dae338eb733e867d18129734ae696a172de604af7733ea82b6796d4060e37db7f39a68f595e291d59667db960503e30585a35ec6c6c22d3dea395cf8d85117285abefd25638927292502d988ccc60bfac217d78ce0ad99a226b48b0a6367c870c9f4df7f5cd08c4614a594e438b1308b7cf6bcc05d470b5c80989f13ba}
\pessHexLine{0b472ec719dd7a70b2a1f0fbd8a7865811faca35282df8bd762ef047399d27abc9908ca5dd8ae32c19ef49e40b9a685fb904661e95cfbbd7bcfdf635f42e00172de3d1aaf2d1665b8f5aaf552fb7f85cc2c794a52f5d6c1605dd3defff6a098e66cbf77f3b113624a8df57bc6fcb725557ffe16c14531d1d5fd7f2c6454d4455e50b5ea3e272d9d82f91ea72d4bab9444a952f7665b3a5bce8b8f372519d9662}
\pessHexLine{aaac9c4cf8272e2a7d37aa33a252772db0d511f47774b779b49cce36bb672272835d69f424f7aad728b2d7e88c772a7fc79de1de8af6f6ef135677b3f08b1e5905ee22efcbac8982e11e0fe1676eb84b3f7abc03095bf981bf7cf72b5cd24079c79cd35b4c4cdd35c56e701f8acac38ae090de91726c6255eae29c0681a6eba65672c25fcb5ad30b9b0b7fe90ea011ffb4637823102d22f3335c0f17a626993f}
\pessHexLine{8c1b4fea9acb3bd3865556d696eeb58eedfb874db36a4bd7e6a71054dbb7030b7c7b7c553bb91e867472d58bb99e5c6e646d4c9b758084ba5cb29693b015f3ccf34fa7f43517740785617f54af2abc3f0c5b0083aead071bddbd262d5a4df3e834a22a3a181a2752a189fadc4529a907b397bda551ef4e40616a125c5209a9b9488bad3205765efab7b2cd8b308cbb62bb691334d182b1b7ed725f71dd3c6be0}
\pessHexLine{c37b0d7cb426641c6d09b800bdee8a7acf4cb61327aa8c7ffef7bf8dff00504b03041400000008000000210010efa4da41060000dc10000029000000416e616c797369732f46696e6974654162656c69616e436f6c6c6973696f6e50686173652e6c65616eb557db6edc36107dd7574cf324a11bc576dd974d1cc097382eda26ae1da4418c44e04adc5dae255226a9bd380d10144591be1628da0fe83ff4bdfd}
\pessHexLine{137f496748692fdecd66d18b0dc392389733c33333a4284aa52dec4b964f8c30f1b190c2f2fd0ecf0593872acf85110a1fa4d52a3781d848fc4b915e06c1bdbb9fc0a12acaca72b07d0ea9370223a53310d22a6090e69c49e808db025696f9c4094a66c590c3cb40955ce3b392b82a4967c8d13989381ba9d069256c0ccff08b66f2d24959d60391716945d7990be85173d44624d06108bb05467948ce3d2f3a}
\pessHexLine{3ccb84443d8362039e92ff18eede0b242bb82959cae1f4d1f9f907c2259c124c8aff323810bda70eb6d2c62f2c283d1aa7dc18b8658877bb221508d40452c9d4258d75720e86b0341e0e73668c48591e186e1355d20a146c7cc299b61dceac81ddcfb7f0e7d6fa194f8f7869fbb04b6bc19069e18cbfb98402da70f3c32f6f21bcc22744059770f3e3cff42d828b9bf7ef60d08227fc25d78a4406d1ab997a98}
\pessHexLine{d52ac54c25646410d544cb2da18c88dcf263adaa12ae221fca39424efb8fc63cad1c4aff7ec685ccf818bea998b455b15f94b9c0c4380a2ca6ec8c65627caa554fb362559a8f444fd87a7d85e613c7b059281735e4265242fd2ac815e61aa4b21ec09da39befdfdd81bd87e0ac1bc89624ce1b091fcf01910dc2463c9acb9d65bac72d266b9a97dbb69e37b6862caf3864c096446423222ba4b026066781cfc6}
\pessHexLine{b75820fb5ad87ec1ad48eb84ba7264a93d5095cc989e9010f85c9cf699e18f99e5abd4eb44ce5127ec60ddb4e1a9e7d82cc22808828c77b108cb9a1cdb6ef7ddd32efcf5ab67c50845a1bd07dd4a42420184bd8ae9ec8c9b2ab710caf6de67516b0b8da942d8d53cc4420db08495e645d3599269ed92ef4abad289bf987e0c5d0b687a195c514ec16f8443d39904408d097d8c610227f8d667a8d715b4516728}
\pessHexLine{fe0076e035207a120f3173716e1323ae796278de85248a2df62193e41c75c14b946a84ef09fdd3a2d7c7f03a13c8788a3d2a72cf95ecaa3c43aba8dae30798c8fba00ade6398cd1a8166105e2306e2174285eb783b465adcc2432d703fcb3435988c64a25898afacc7445134e6ec92b99d6573f471a69ed0a687a6af46b00b373ffd0e3baf7760168817fa6f82a6a8fd3040de65311f5b7870ff61fd09e9435f}
\pessHexLine{50e4cf3f7c30c71800ea3fe769acbae8bb66d7b84ed1deaac549bd886122777a1ac90227b0e5f01b9c710c94446717b5aa55a89a38032d8aae5059c2aff043426cc5cd49908f95a1fa73e6f6750fe655e17813bc3bebf0eeacc0bbfdcff0da4df0ba2a2ea9291cfa294bbe2f71ae4398f6797a79a832ea49d80622b2585277dbb45a69e826ce368443a221f633de90d1c5d41112dbd3bedbf170018577e98490}
\pessHexLine{6a755f3b248bb544eca6b9371912e0533ab07c10f4daa610c130823de7ecfff6d444e4823dce450961c1f425d70b72dee070d6ad7c51f88cbadd49dc6fb8dc1117dccdfa1c3ef1318e8419af42cb8d4d52a5356aaef03e0e82528b21f3a73ab7a374269c73f5e6056eeab349c9dfc21b3a1d0c9b43c645cd89e12bdf296846ac9c347133ba8780063075aab24bf3a468c6c930aacd51fedbf0622a21dd936736}
\pessHexLine{650d7760b07a34906a43be559363babd2510945a7c6964f479d3624fd08f07346e855bede644237b7943e5d84ddfeda815460dc99a18269ba8b4bd8e23e15cf23dc070da3ae968dccda3e93e530ac269d53bb1aeb1701235253f7147ccaf917c2baa73eecd03c8b9cf46d31efe450d041faffb8f56bc83823b7df3fe37f7bc694f6ac24e8ad571bb542fe4e676612055f760a3ea9df2a69e81f366f16b460ddd}
\pessHexLine{f5737cd123b898eb9754377866a27dbd9eeee8fa9424be4524b3129923cb66dd2242996bbacfdd7537ad82335369bcea1877c8053c5be375871b77a34240150e2a7fb12242741876a5faa61674b81d713c5e92241dca058a9eb08c61b232e36f6fc457decdfdbdc7b84b18f1b2871ebeb0f575d0f886e2aa7bb64d18e177b045a7497fa46dee148db1b8f178d4080f3edd5e233e83e1348890ebf63fbc057110}
\pessHexLine{6d3c1149331133d570e0036c8877cbf292eb01524f63ebaea4e82a5d9cab4ae38df5c3141cccb5aeacf2210e60844dd8a5e59a50625e3cbdd627733a2812a76aaa344553a28ffa0e3a1178117eeba3e96e6cb616aab225fa7e6c603b0bf0529fd1dfda6bf9df504b03041400000008000000210003129b2396000000d60000002d000000416e616c797369732f46696e6974654162656c69616e436f6c6c6973}
\pessHexLine{696f6e5072656469636174652e6c65616e754e4b0ac23010dde714e3019a829ea0145d177a009b36531c98ced46402f6f646c1a5bbc7fbd3b66b32e824f09129fb1b091976333205e9959932a9f4988c56c2e85cdb9c602833d30228960ed895c460d504f640c0d75e25b2a6060df05902935553c2484b308420d17d8c1b865c2a0b59b958dd0053e835d5c9505bcffee2614474d3701dc73fb7fcf2437794f8}
\pessHexLine{3d3279685af706504b0304140000000800000021006e9ceb280e070000341100002a000000416e616c797369732f46696e6974654162656c69616e436f6c6c6973696f6e5072656669782e6c65616e95584d6fe4441abefb57bc9cb0339e2689662fb3096818c20e62344b604f8c5a56b55d6e57c62e7b5ce54e270c1212080da7fd9010473820b12bed7defec3fe95fb2cf5b65bbdd9d0c4bf2d576d5fbfdf1}
\pessHexLine{d45b515553b7961e69515e1965661f2aadac7cb490a512fa712df35ca54a6a6b82e09dfb6fd1876a4da22c29534b650d89dcca966c212957adb1d4b43207855ca752664a2fddd6b2adbb86ea36936d606bba966d3da3bf14ca5067a4f1dc1d642a9dc935d9ab46c6646a2a556e59c442a42f08c44dadb4bd5446cee8fe3b811695348d48257d72f6d967fb6697a532aad641dd484d26c54746efabe59f1bd90a}
\pessHexLine{5bb7c66fec309dc16663e8cdfeeb5aa775d574562c4a4946a676d4f0b814c6a85494819136a91bdea14aac9f48d1da851488d4833f1ce26b6fff53997e201b5bd003de0b56a2554ef8172fa8a287b4f9e6fb2f297c892758452f68f3ed3f782da2e79bd75fd1454ccfe4e70826935c44f32d7b98f52cd59625142c106c2a765ba05191dbfe934bcfcb2808c462d1ca157de0731b1a758df4dc90f4f074478ea7}
\pessHexLine{5260cf644e795b6b4ba1f6d643ad1a04447e89d9554e6ab612259d90e6f46b8231244b23e92808b050b7b2f2a212d3a5e9545ec18ffa84c50584af70f3faaf6c8b579c81f4de51c4ae9dded8d2583ec868f3e33f755ce8cd8fff625b165710534a4b17a3a7ece04883dd42ac249d6dc3b7a70a9a261ae8003ee77471aa06cf2e7acfa2511da1d42df2a6dcf3e22a490537420115e0738bbffe874cb74047f957}
\pessHexLine{22a3aa869e3b45f1c57ca071a6155a82d34774f3dd4fb0028af24e93a4d3772135845b33b9b62467e6aaaaa25e627b49cf51ea897c99b46a59582ae2aa2b935acb794fd1e9bc2e33efdd6046532a4b277f7c77f2e45bff15b57989bf75259722f00627ace32c867ed4fdac69eb2c61159932b6558b7930b80587c6b437b55156ad64d243cc17e76327140d1ecf4f7c5a5dfdee96d7e109d7d110658e2b0c6fc5}
\pessHexLine{5b540c597cc2bb5373e0fcb56b21f3f0b45fefb45a4172fef0348b5cec78b19255c21b4ee93361673d6352e74929bd8c8223ebdddf7ae30031916bb88c963a1feb3829b8af8f36dffd7c1edde699afeecdebaf49c7a441860e7cfd0b9da3673cd5b4e6069759198a01d55bc5b00a0989df4b7c1173a005d5babc1aaa88ab4299a736e622b06d27e7c06306dca2f1bd9c76766af1ff33f8145a38323001bdb1eb}
\pessHexLine{7806c3c15f34d13634109f2cea4e67e62e5a5c58b85fa5abf2a115d9d689921e195cbb4a0408f2c803de4e0cdd1656c2f13572a4e70758f9fbd6331f5d5741a691298cdad1e778de949f3dd35cb69c7d43ac1227f2cd019ba695bb5a7157bf97c4cc363b1e130c34b8d1afae4707ac906b915af265b1bbb6df7219fbc4c0b3c5a55d7f2f95e5967ae5ce7298130c7852cc495817a3600fb47637069078450edf}
\pessHexLine{f520c3e359e521de077ea49db6f018bb8a8fa037850e5d5dd497907eb267ff20351a0d9f1c36dc5245e531d0c787b5316e2176f8a0109f687b5ddb64691dd0166f734e9e70868a6a56cab8781b49198076c0106e2eb0e2c774d50830cc9fe01b02588f03159ce1c92dd813fa63a97247570f7b51c483d97dc228e18613e9e6a9b46b5b0c2dc33cc650d7c111f82d300e094d75eec6388c495c127a690b330bce}
\pessHexLine{445af8c98e1c72aa05e461c823168de1c2606a11686e4108835528ae54f02833a3c7856897507d5907159a9b6a376861cb505efb01d116ad443a509f7bd260ab018dc85642a77eb863f471666e81c10f0ffd1042fffd813f5c011d72e4c2c3f83072aff6ded1504c8c120d578b13754ebe13f874de76e98820cdec88fa239b1fdd910d5931de8eef85c707d5bde368025e2c32814388c31dd02bb4a33bbe3fd8}
\pessHexLine{302e4bcbe38aabe53db4b031d98341fdcebc92f2db0ef5e490c3ee6d98347a9bfa43e3f74310883a37f0c2d4fdeeefdb9c9d996f7b1aa34b318506de8e5511b34e2670ad84e079dfe6374721efc2085f4e893fbf36dffecd35764a7b1160ff2a9e4362c492cff652e63cd7f48d48345d0e8b19860354a83bcf5d57c2ec248ae27e2a72544f66c7bbd316128ec895768400e9c68b119f3ebe033e9576caf90c4e}
\pessHexLine{fffaef9b2788f5c962a05871b83f669c19202c5e79f81fe1f6ae21f2b35fc911b81127bf178e29f3c05732f918254ff36cbed71b771c1e7c6b8efd5045e8c17dcbc729a7afa6a1ff460a4e9447ec9d3cffce2a87cac9152c94b7dca14ab9bd054cc70a3f2f61c4963cfaac41d4dfa164b47dce8624ba039ca72fd4ba7d7ae6c43238ac59120b825f00dfd43ef543e364c675b2ddb58b5958787f7b63d90292c3}
\pessHexLine{9b72d713d8f226264abbdb4ea75d4bcf3ed2177c9b5db1d7de870cee95720b38febeb2a62b2a245ee105df27d418efe18611e2dc58b68fdaa53fd7aea7de334c5fc320bea7449003b3ea0a47cdad975968dc371a6c9dbc115d57387e8b0fa65d07e03baac8ef827537ae2f1d83f773cd9ef25c1480997f7ff3bf0aff03504b0304140000000800000021000a8fec198d040000de0a000029000000416e616c79}
\pessHexLine{7369732f46696e6974654162656c69616e436f6c6c6973696f6e52616469782e6c65616e9d564b8bdc4610beeb57547c9260560ec1b9ac3d817d391b08f63e02862c13d1a32ecdb457ead676b766350e019384109f02819c7dc921f95bf34b52ddadd13c771332300f75bdbeaafaaa7a44552b6de148b2726e84495f0a292c1e8db1144c9ea8b214462879a1b1106d241e53be625cb4af9815335c2a5e9c5d5f}
\pessHexLine{a7d7c8743ebd422139b651f4f4e013f8668a508916f9817646c031571c352809964435e31c39186f0863e642c119a3df5c4c848d84f16a1a4d535a500530903e2edc35ca0a941698e424af980baa21173a6f844de1e069245985a666390674fbf38d548d124c4e5f1c8ec5e4758d9a59a54d106c189db5391a035b8eb02844eea098482a99abaa6e2c1b974859e5b68f7052326344cecac8a0cd54ed2450b1f6}
\pessHexLine{9c52b76364d6c0b3cf3fa5d796fc0af353aced149e395934635a78e7dfdf420587b0f8f98f1f20bea35f840a6e61f1cbefee2c819bc5afefe1ed005ee1b7a89553799b8c56e631ef4caa9549cc9c433213032f221d9178f1975a3535dc252195d0e6b316f3c6a3dc683b5c364cdaa63aaaea5250619857d9a5cf855613cdaa7d653e75adefe4f020f1fa546e3ac8cb4c1dea51542aaa354865038027a78b1fdf}
\pessHexLine{3f81e117e0bd1be03b1ad74b8d90cfb12323c44bf5248a5425ecfe682064443c55c4c340dc2c67baabb09dd798fa4707018654e1dfc801d9c1e110c6f308c0d010c14d88345837c96a318a228e05c8a61aa31672424ebd9fc5879f4293764224e4979c16425e08129edd3562965acd24654387274a4e34e15ec1e4496ae655958448a4787bc4b9764c0f1489c3789e8a0aa51b992e4a8fe08a3cf4313bf7e339}
\pessHexLine{e87bb8d9b21caca28eba70fee47563696820d68f4624868a256bbb80255a18bb3a36d2e106aa2a9dbe519a1f6961a7155a9177844c950fe26410d7c42e328cef093ab90d22d39f900fa0710855f84a3a6c64b45e19da39a4b6d574f57fd208b1d6cb40be8954e98cd8390c9edd917f5e7166ca68099ebbc7b071687b79ec10af4a91841cf662872c040eda996105eed3f34e3a9d5c694d2bed01b525265ad787}
\pessHexLine{bb0a5d36210b02ad8bb23720fded2c5fc067f01d503e7dbe9d72e9bcbbd9597cf8132e839c16425a62a68a8ccf085b98ccb45606b2c4cf076dd4944419759d3bb58a3a96f5127aca1a2966a41d1acfeaba9c931f725b91015d3cd986573ff34912662a2bd11b61cba834252e27cd9b973633e21d6606cb82dca72bb193d6ea9eac33f7a5c5646afdd4d00529380620e04f1a59a8925331c87282c76e1b5d3e07}
\pessHexLine{55e184251e71a7b04ea175ea92861bc5f3c11447d112e83239bc7305a114a7dd38fafbf9ca11e85f69dc6da230f98da4a6d0f25c7cfceb01320fba9db03e2ba3e75b78768a9d258b8f7faf0d9ac797e9ff043076d40a947a01fbf6a4aff25aca0eec10e2d5b2ed56a3cbcafb194c094dcf494a1a5beb574ee00cc548e9849ef3a96bd623739d756dd9a8c6aa993d84e5f5a024f9bf09cbdc41ca02fb7cdcd116}
\pessHexLine{09a02ee95f4f17e06b61886a81f92fa55375b3b75d5002256876daaea9aeb91b7589fde5fe8676ea6679a04d2899b62f894f69ad47dcb5b3b7edc264d4d5151577cb1db20a9f54a8082577ef47ffc6fd03504b030414000000080000002100e8d34b7dfb040000fd0a00002c000000416e616c797369732f46696e6974654162656c69616e436f6c6c6973696f6e5363686564756c652e6c65616e8d564f6fdc}
\pessHexLine{4414bffb533c7ac14e5cb759954b688a9ab4258710daaca012d5b29ab5c7f634e31967669c6429481520144e48481c512f48c09113773e001f623f09ef8dedf5ee2605b2cada33efcffcdeefbd376f45556be3e0a162726e854d9e08251c7f38e3523075a0a514566835d6f29c9b40fc2fe5e72273a50d823bb7df8171ca2487542b67b484c6720b75339322854c545c91ba05ade43c81c778c21cac37100a5c}
\pessHexLine{c903a9750db97096566059554b6ec03055f01898cac0195155421520393b47dfcc41a5ad0306b59673a52bc164e0f0a4d6436174538336193709dcbe132886929aa51c9e3e1e8fdf124ea06bae10173e32d817c5c73537cc69635bc19ad1e3cb945b0b1b8e789e8b5470e56ca0b44a7555378ecd304ccb53b73ce140326b05861f58eea6ba260954ecf29033e3669c210bf7debb8b7f1bf2139e3ee2b52be11e}
\pessHexLine{c98273668477feea142ad885c5b73f7d05e119be212a3885c5773fd25e042f1657afe1650cc7fc336e34a9bc8c268379987526d560123272886622f622d41191177fe8993d8bda501e6166f9435968235c591db10b78d630e59aea1325726daab69cd6693ae1563726e563f1055f973c1d522935f2034a3be6a3bff56cf1f5eb5bb0f7800cdcbce649ca4c06e112cda6fe47bd7eb8b8fa01a320fcd7943eed95}
\pessHexLine{ce996c3864c0aea93c593977003a6e0b34b18da96563bd658075a70dafdac2b6101ec37e9b15a4b354f87a17eec3312d66b8d8477aafa068b08ac669c9b3063381c2568b84bfd2f7f7bfc068eb1876f760360f00f4cc31ccc6e2cd6f222e456c72b978f33b498f847549c5ab69c5eaa4aaa19ca176899d02876b62df515e41a082e1b9509cdccde6d8475638712edc3c46eccc25b5be984a3ea5871145e92044}
\pessHexLine{ad8ca722e31dcc51844e00425bea0b101e2d194a5d8ce0787b073183ae78c1a2287178b2850fa688970ebe8017e4d736693ae99122cede7a6ab9ccf1702855a2f8bb1439f909022c0e77733de34db2cc806aaa699f8596f9fb540fc86e8b779d752f4a245705b616c5d0bd9e41b63d5a524f90d7ec624f6aab4bb4afad3dcf93b51c846f09aee726b4d80f964e8d92115af24b963acf08cb324a043dba446ce6}
\pessHexLine{47e4f94d39dab91f8e76a900310198f3c308a62b655a1aa14ea75db06159a3017519e6b5236b2002336c1a754ae0a0aca30d96961c352ad732eb24ff11c2c6aee4b96b93838d86d71eb65645327c40de28acaea9efe60eb5ad79daa34976e86e9aae077766f0e6a4ebffc6c8fc49279cc98414211c6d85dd3db1162808cf1e7efd1cf9a0bd1d78fd217c2fdede89b60687feb49e15c91d1cd16a30e90ba34464}
\pessHexLine{371fdc72ecfd6c79ebbed3ae873fc24f5742446ad54822ae7de40e79a39ae85273d48178bf6f4c74cbea5ace717fda3999edeead5043b11ef5217e3e423404ca1bfef56767bb54f719c3a7073b943ec14a992531847fffb1bb47eee0cb075894064aaf4cedb55443ec139af087839fe7c8d41289e7661398a71b94148ad1305a7187a358f162e5e4a38977bca2bb429ace3b83ae529fb7b4deecc9733169b9a0}
\pessHexLine{100626d095277eb856a37890dab34de164285eaeceb9c4f10aaff27680f47319c73b55ccbe6e54863f51f2be921757df40112ff70b3f3de892c4ab30a6b18e7429ef24ef5605aeaf0f9583d8c587dd4429d7e603b5a0a2063cd80a15f1ede24e9f24be3591be761ec56dbfbe8412d34d3d7b88e5bc3100869be18672ddb8dcfcb6dfa471d15e0a694adea9eb8380ab8cfefff597dd3f504b0304140000000800}
\pessHexLine{00002100b7255fad1a050000a70b00002a000000416e616c797369732f46696e6974654162656c69616e436f6c6c6973696f6e5365617263682e6c65616eb5564f6fdc4414bffb533c6ebb68e324dbc22128486992d2036a032922218aac59fb793dad3de3cc8cb376a0520e15a247901027540e4880c41dc1b17c93fd24bc37b6f74f9a2240620f6bcfbcffbff79b379645a98d833d25f2c64a1bde974a3adc}
\pessHexLine{9b602e85dad7792eadd4eac8602aeb40b6ca4787c7c7e15e3ed546baacd8d7b46ba523b520d8dc780b1ecf344c51555221581426cea040612b83052a6741a40e0db80cfbed049c30537461705fc89c3648c7201874827c2423102af1fa16634daf2599c8583804ace3bc4a489fa5a934d60542d9199a10f6c04a35cd11626d0cc60e6c2c68a510130b5ae50d081229eb8472a0aa624239e994831a8936848dcd}
\pessHexLine{4089026d29626c2bbe1d9a4097a8c8393d12b827a78f4a34c269635bc19ad1611da3b570c311a6a98c25431328ad6282b3726292fb72dd22c27e2eaca5aaf3c0a28b74c9122844fd801076131404ecdd77b6e87743fe31c60758ba0ceeb22cb814467ae79f3f85027660fefcdb6730b8a037ca0a9ec2fccb6f786f0867f3afaee1c9081ee2676834ab3c199e2fcd074967522c4d06821d92991c7911e9c8a117}
\pessHexLine{7f607455c2c5b02de50095c57bb27b5910e943318363cf97c31ae3ca177064f4444c2441ed64bcaf95333a87dba8071f55d4c8aaf844c9549be258e7976882a083b0f3bb52fd099c52b28f9b129fc11925ebe80d4ecee1ec006399b0cee1855f3fd40a8bd235b40860a97a7a4395d683943c9ef87a4f090c43abd361102498829be93603dae332078fdafe0c4ee0cfefe064388459860629c00ce53473a06167}
\pessHexLine{97bae7c842c38c6a2511c017400441d87d1fb6618390fe1aea917f34232885349fb6c6c462a8a1e94cac2e10ea86ad6eea34e136ff8d177123f2af70da869fb41e6261e980dd9a05d6820f5635e9ecc2a234305846896c55443946ac4e0187af67d47a58b1e812e0f42288968991a7362730b3451742f6df527db4ba551a9d44bc3a7f0f0c4d81b609972297c9cd2e5df9956f02bd11dd4a0e7345c0cc5ffc40}
\pessHexLine{cf31e1fb13a5c33bbbfe390e025d48b74605a9029a409a26dcb2d551176f35c28009f0ead75642ce28a6c764b02408e314762c1878a4486b17b6161d993451cc074140a668a9273c2561fef2e7ac1e65cd48e1fce52facbc026a1fcff832b8286fda829fb1adc2515687e45459c89ad03645416efe69a5b68afd60f3e511622f7e84a2ca9d2c731a6c7474b8a6bed2ed9df9f3ef879bdbef7ab585e53a008b62}
\pessHexLine{97d55171f5a859ab90d2a2591712bba2dc45b13009111098a4cc91cef51b88414a96aeb3f62638eb3c155844a9cce97a3a0741c8d484c502a7355ab75933a23e354e8a011c537ee1d823b79c946577e8fb6140f91ed12cf7354a95b0a85c0380f47a8c3bdd7fc5a5de7f0ae59b98448a5dc98c0a5e44573ce3d34a4143c78ece25b5afdf8e741a19ef245ac972c1a906ae20bb25e3354e2cbabee5bbde8d2c99}
\pessHexLine{de4e9686af7305659f7c03985b84add739b4b54ea2d5ca1714622e748211e3dd673622e043ac4bba21980da22c890934acda433098ecec0efe739e6f538e94de9027deabdf20974a98767c76d3ab879e3c2e83afec531ef42089e42b8fbbc284a5d0aef5d85292bb449afca026b5a3933652b7daa825591b985fff1ecdafff20f2f449f703b7e952e5fc7cd7bbcc602554a77a8b2df1ab8dd26f452b8c3058d2}
\pessHexLine{e70926ff2b25c6adb73beb84e0afb9c65fb86bd4b833de5af2a3c5de6b46845ae43269124b824c5c223c60bd9b9c2627af8d19e11c7f27f82b8f0f9b9f200f4849d1e748a47c33173c08903e63bb6f127ef7ebbffbc8fc0b504b030414000000080000002100eb11b333ff050000e50e00002a000000416e616c797369732f46696e6974654162656c69616e436f6c6c6973696f6e536f6c7665722e6c65616e}
\pessHexLine{9d57cd6edb4610bef329a6b9942c142676d28b51b7b01da7019ac64e8de650c32056e448dc98dca57797b2e4a2406a04817bea0f50f454e452202dd07befe99be8493abb4b4a9425ab696d402277e7e79bd9996f56bcaca432b0235831d15cc70fb9e00677fa587026f6b84a6b6e8e585915a802be56561605d75c8a23642acd83e0ceedf760074a64ba569841daee8396c508550c4f909b1c15d0070c6bd41a}
\pessHexLine{3508e9dfb59155c5c530507581a0f0ace60ae154c8735a7412384e4925867db235019d3292abad8981429d033306cbca90c0ed3b816025ea8aa50887fb474737e00e6485042ea5af0c76f9f0a042c58c54da6f2c28ed3be770cd100e063ce5288c0e8414a92cabdab03ee1d2989a9987bd8269cd096fa0d124b2b23b50b2f123ca9be923331aee7f7897feaeed7f81e903ac4c0ef7ed5e30628a3be35f9f4209}
\pessHexLine{5b307df9f337109ed113a1825398befac9ae45703cbd7a01cf7b94eeaf50492bf23c3a99ab8759a352ce5542660d921aefb92d92e191dbfe54c9ba82b3c887f20085c65dde3cec1443a9e848cbc7ec1c7c15ec8f31ad5d00874af6599f53aa0d4ff7a4304a1630d3d8a35c49cd9de4d39a0953975f0a3e90aa3c72c51214921246d5619893b9f5747af9e2166c7f6ce199498571ca5406e10cde75f9cf5bf970}
\pessHexLine{7af53d8565035a127ad60a8d58512364c096441e76fcce8fbe6990982abd2a6aed34032a52a9b0846631e9cb5a641ac2bca2e45afcf011585811bddea5676b9a92fea679f8ee37b70b5bdbd09f0400391b213c22595f7b94cf012f30ae6455171e5cb812534a6e8d8314c1f6a2c9c6e880f7a90bc311d96ef3e74b629d311891b5e9d58f30ee011f804d1d8c6969649b53c00660a191e29afb02d0442070bcc6}
\pessHexLine{706f4593c5655d185e15d4596672d2584aa5182ad868de706c60dcf1e11e6b3190457663b682563851e770ec52e08ddb578241bd47c75926d4c5e549d0b14caeb551754acc406f6ffff239fccc067a93af84655992cb82c8e95fcfa88b7d5d8d393959e290791416f6f4d50f8f3c561cb3d440278c0213fa8270500b48e89f2af809b35b7ddab22b5110342c0507e2011f7222b119471c375cd05288ed9e9320}
\pessHexLine{c8704044cd864422bb9e81229b0685464d2c078452e021911d84cf5c9d876b864bacfd379cb9eada8d22b8b779b7f16139c05ad6698e991d0861e806c651fbeefa282e5905a107e4ac4451a70bad8d841a9b670db75df4e0ed9f7ea1c177e1282ef4eebc85f81cf9303776b144b8b02d34af695655c564068a125cd9f9481bdcd21b5490db82917dc38822a7af7fdfed253d3528a6afffb0261e1315c6259609}
\pessHexLine{c18ecb46d81f9ccb6052d120433542dd5a7627d7263559809e34e95a0c57d7a99b532b3927dcdc9abefc35ba73cf71cd4cb41bfd2cd2790c85ece5bc89e01ab3f9935b8a9942ec11b9f7f2e9e5b7f6e3b2d15e38c124679a7a4d29aac1c40f7347558e0b0b093927ab0a075c2090b4514c68f884b2d1c9be0b20217796ce92854aa07a82b09bf0440eac245d4fca28eae4bda2f98bd92c712ee16babb6116cbc}
\pessHexLine{00054a198809be0dd77e5c5211a2c8e65d353b23a9325489d5d822beb487f0b461e7ee50b3024d1be4aa16a710262b4e739bae3d34540905658409fa76fb65146f748a22575c9c26bac274654938ea089b5e6fbcd9c048943b7cfe1a4023aad1f3b37449f2ea4d43c6e14a816816eb07a19d207e1a530ca4d5cc0acb665eab67c349e812d18614ced346732aafba8447626d3166ae551645838008d13041f740}
\pessHexLine{6fdc6dadc844c8db3b916d9496f596c27088a9c6437f77a186cbdc11bbe2ebe4da6b44f166bc416ab1c0f7a905fc99167c600e19572b518c27b4e4abe69af708fefee5869d68ae9375a4328f36a45969ab315b32b812f1068c27f146ef7f286d463e40badf0d39fd6058cd416e4a1cf82b6eb80a75e46abbaae9463f63a62510c49346f1d4d8066f5bf1dd9092f9707604cd6ab7413df69698fe138fce026f69}
\pessHexLine{319a35c6dae9b3acb776062d5d476cebb4367a36712d99751b65713c9c799ebba164bd593feb1a7bf369e4153bb3f5cc5f26ac2b3f052f20ef38a66eb15710fafd4637909c4aa529c8848be7ef5e5f3946bd3cde745d44ca8e5fd7fdb2fb07504b03041400000008000000210050f2b2e82e060000de0f00002a000000416e616c797369732f46696e6974654162656c69616e436f6c6c6973696f6e57696474}
\pessHexLine{68732e6c65616ea557cd6e1b3710beef534c73e9aeac6c622739c4895b2476521f54d7b1510468902ca85d4a62c225d724d7b25b14088aa2484f450bf49c4b81b64fd07b1fc54fd2197277b592e5c4406dcb5a91331f67bef9a3445969e3e09162f2dc0a9b3e154a38fe68cca5606a574b29acd0ea8815e22c12d7927d2ad9f463a26525f99970e7addce193e3e3f4803971ca8f3933f9ec884f24cf1dc245d1}
\pessHexLine{ad9b9fc0d74a4cb42961ac6b5558c06770330e152b0a5e80f53a60f85458c7cdd0ef197eca8d1563c9a382e7bae006982afc163faba4c885bb89163be0273593680ce4c2e4b57029dcbc152956725bb19c07dbd6bb1ae98a2bb039be15f0584cbfaab8614e1b1b3696949e9ce5dc5a5801e293091ac295b391d22a47626ac7d064742978ef817625b356e44c4696bb4c57b403253bdb47bfdd983367e1eebddb}
\pessHexLine{f8b3b27fc4f33d5eb919dca5bde89419e1c1bf7b03256cc3c58fbf7f0ff1093ea155f0062e7efa8dd6127871f1ee2dbc1ec201ff861b4d22af93970bf5b86854ca854acc0810d5c4d06fa18c48fcf61746d7159c246b3839d4f25ce95230b9bc7ec4adae4dce8fc5b77c85b110a2e7a270b3752cfb443d347a6a5869e159cd94abcb439f254fce785e7b669ae5637f46830821ef3aa135d8c7f5b81496e2bed6}
\pessHexLine{a66346596d22a93150a0b463feb01ba38b1fdede809dcf407235c5589c407149e6cb5626be78f70b5248e45d12da6b85f6c45460c88b45445e34ccb70123fd9711e6fd048c9e3f26e97814229ec0f60e6c0d461b9b9811c8bd5b1f6d102ac252d1869730f76cc37604f88331fff90f20a730dc7f52d6f43fa2fdbf36f62f6fcca1f00bad39ed86c7f40710316b45607d6348c724b4e78556b5d0c5f139424bee}
\pessHexLine{60449f68153fcfd829877d5ab0985ad6c7a2599d55b41c38482b8d843d832269770b85ec3d6b0cdc7ae531f7d3ad4ed9d0421cb2764f945c519a644db7f248495ffa53443b42b487881563289260319839bca8f43cb3759ebf7c00f98ca929f68265d880f7307b00bae453d6a1924bde07e6527ace244fcbcad071ad8ca562f7ea5e22846863739d565ca8d419a66c261dc49e4d58b6cfaf78d86db8ed5d1935}
\pessHexLine{6e207d0243460d9e64bc9949c7a52d9994a8d364523f8d56736863ab590fb8b59a6859e0c7504a2b0414a2f48ed42537226fcab16d253615aae0679422e82164f88b112f54ab9c338c3fb6722699d9c5e7935e74361611ea58089219aa65fc64d872e21fb0dbf4b89951a72d91e390395db4634f38eaa0395e37f0926e2681761f10e93237d79987e77292e22c5b00d76dd8ca5a1208bed169b19de979db484e}
\pessHexLine{da42a4e04c8c2e316b37931e886b41568e82586def8c7a92fb94b384d2f363d084dceb7b03323d4108a278e290e278291992453674b990afcb3d6415050c9f088539fafeaf86996178dfc227c4f538c3cfb3f077f1fe6f54f9f79f3647e6cb3ddab7cc662ea486aaca378ba66978bb9a628b8fbaead8e897ca066ce1ab0963689f7d6f7a27fb66d647eec950ea7ca09d0d0bb213b3ca3429d460aeb1b34be760}
\pessHexLine{645329972cf333a032bc38c01bd0ca14180dbaa689497eefdefd41dc5b485e6d0d62ccfd417cdf8362017bb009deefc2b9e788d54e77c4c3539f6b533c32c2cd4aee44deccd9b49a9dfbdb4bd03a6273120b2ca452cf395a07713703f02e41f6a282e3be0c199c27295de0c27fd8eccfadd5a177f534ab8c3825c876aab5b7c52cc72eed56bdf114d2f8181353970cf2db1d13cda28f4039e83cd9b83388fb1f}
\pessHexLine{1b8e7b0bc4f1d87b95a229954d422fee66d79587d3a61f58d7a073dc23afadbb29e92e47abad0eba840ac98bcca77dd58d175fa9156e5b17065bb72369a7b163440608350d9664de2bb4667be79241104f6a05822e34a29b0db3d9e5a6169a497cf7ce2a75091e1d750571797f500556312c193087e00be96b646ad554fbff8d68d495f1c70f45592585622474ddeb19a56177d55893c58b726aefba5d55e157}
\pessHexLine{24e57631a229b51cefed26d2d6b50bba36516769ee696b139e6406fddb1792b482b0486a3d760cbf1d604f2f251fbec15781af6c880c0ea987936073ddecddcd0e68847e94f6abda460884b775d9ae9591dea987ac1d8eb03de0842e71a63d554bedb883f18bd35caba9c1477ec67247be2d2cc9a6f4cf0767615498ef341b836a320c715ae94857cbd3b08b385620be3ef8fdf43f504b030414000000080000}
\pessHexLine{002100fb926af8c70600001d1400002e000000416e616c797369732f46696e6974654162656c69616e436f6d70696c6564436f656666696369656e742e6c65616ec558cd6edc3610beef534c6f9257566c07090a172e9038495ba04e02bba7185b812b7177194ba44c52f63a69811e82a2bd16e8a5975c72689fa0f73e8a9fa433a47e77d78991a0a82fe252c3f9f9be99e1c8a22895b6f040b2fcca08133f11}
\pessHexLine{5258fe60ca73c1e4032deca2e056a423f13eb9a755c1b5484f54a5533e1addd9fe0cbe5b7060ed71e0cb5273638492c00b612dcf60a63458949a8b0b2e2117c642c62c8305336edfb0828f52c56733910a2e2dd4fbd21b63396865992595974a67115452a0ce22bf02219da49065854ac55c5813c3f69d914495a6642987e78f4f4e86311caaa21439cf0e3b8b2355a26726c547060fc5fc59c935b34a1bffe2}
\pessHexLine{06a860456dabcec031bbaca11a196e13553aef0bb6fc9a336da79ca1cceebd1dfa5b1138e6e9235eda05dcc5d7a3d10542cba63987d76750c03e5cbff9fdc7d128e33328b5caaad44250faed101fdf12b6c163a400ce42b8fef937f0eb11c00f703a81832f21ced1658d983e6742c74a72f76eb9bfbf34eef55448a6af2088ad4008a10c6189266a5b252c4de8cd9baaf81883afb8569b2dc6655e1932469a9d}
\pessHexLine{196456695e349126172caf782fde0015acb8809bb487c4c09973c7038316c1cbc41cb5805909298cbdee03a859eb9119779268302e183e6795444fd1f981ce65ad06bdd83f80e9155a15928e12b5e8eb25268e8b5d8a9c0ef32543b50e16772e69d848952424f0885890a0c19a84d3da8fa835193d2bfdf366a723b1888e5de9b09cf23ee7cbb8a8f26355c98c67930e6304bdc1f75350adb9ebf05c354e02ff}
\pessHexLine{358c6d8e6dc6115dd880e1064711bc49af0283f3750c4eaf7ff90944f494bf409b2421c20904592d58748201a3ac75c2f4064584af97afb4aa4a38afab4a2b65cd20c571d588e0d21382b8607c39b76009a272bcb77536dec5ad2655913a223056b32712086541e1bba0c902bd275749bd706843e043884b65200971b74b0de7d386e20333f06d351b82d62e268fb782a77c80e75476bd2ca1dde7b5eff48e58}
\pessHexLine{6bb8d79770ea4e453da968d01322172ca65442014ff010323fd7b0872bf4822f2d085c7afa3beabb261da70ba6318bb8ae15be385219799760b1444f99a5a24952551413cf13bbc096361fe0211ad257798a0d5e61287a820fa6634a4acbf0960b8a334c3ad8f5c9e08a8c8a6348dc4b02b0030dd348c04b14eee8a95d59276840cfc0bd8d54bdaca97ad950d5c4780e1930b42d7a84159cc9f605d2dbb2e530}
\pessHexLine{5612afe6d3fa7cafd67a35ea30896a48fc56034cd4f6a221afd1934aba2680101665823444bdd424d6f52cf7f4489c0e582e5ed1259ff1c11579630515b7a8a021247650269dcd0f50714bf85762a8c1ee71d009f498d8c0c350d1fb2a6703c283ec8a3a55131afeb6e1a1c24965aa994c17382c30cd814e566eead30aafee6a9ae3a0d4ce7c319cf09cfb56ae6634bb8d1e1d02d65d0195e17eeca3f68d5b78}
\pessHexLine{42f5a7bb99e6e71597e9951bf088656fb78f7396e2f2a152f926a68f089c1eab59e86e49ba5e668027d194eca695ebb77f0647fbd76fde85dbbd33e7fe4cb413ed46d32bc8782a327efdf62f54c273c3576b5d48cbe75cc3d14d7c06e5f828ced57c6fbcdbaf691fd947e5d15ac7ad516a5224f03ea3c8c10ef691369d9c32b879a48dfb03fa7abe4daf929411830b741155e3d63f7ff7b3d0bb112d226f3fb1}
\pessHexLine{1af3094df945d7236ee5c0c4798b4d5b520fa6bf355a1d66ef42d88675fa9a77f4f823bcb31b41b0b3ef97618bc426a54e68633e84ee542fde6f700843446c62aa69d4fe90cc1ee233cac4054d7b130f135d7166a12ea1cfcdc18c5146b932aa31e3e789df5c4c56cdd5f052eec74e86845b8cddcead1b719db5510dc46a63bb1d45ce2efaa0c57c611b875d835e1deb8de5a5f9d0585f27fb606a8ffdc98376}
\pessHexLine{a07401bacd90e6b7f1eede16bec9b99cdbc5f8eeeda64972f1c6d9d1633d18c49d391ab3db4e4a27fd2fbac8ba5fde0fb731f90254c1e76c387fd740bc27fc7abcfebf026f27e74f0cba99740f95197cbf1ec0d956b07b7f7c7767672ba8a7daf1fd7be1f77be1f8eeea40ba9e36c35179306ab6887566cff60ff093b51cde98f5a43948cd2e2c7747f6006894b9d943c8f9682495f417a0fb62a0382f953e1b}
\pessHexLine{c4389c3bd67b4c7d1db413c9e7e3bd1d5c0e05d19bad6035168bbc0f3f9be79a15eb40f56ec9d7b2fe9f020e88cbc1e70dad649b78abb74896866e461018a558d23ae335c6d7bfbeab83f65e653d8c5959621e051d84c994be4421c16f8ed8a20943b3bbbb47b2b4778534edad87fd0d53cd26c69a41b4adb1a8974111f9dab4baf5f9076130dceb62599664a8588b697f1bbf0ceae6861990c8995f6347df7c}
\pessHexLine{74ad73375f16d0f19984ee9b834e3163541ae53cd17c964fde0f0945e2d5d775c611dadbfdffeb5f504b0304140000000800000021007e16f484bc060000a713000025000000416e616c797369732f46696e6974654162656c69616e436f6d706c65786974792e6c65616ead58cd8edc3612bef753d41e0248adb6dcad9e998c8d78034f36931c1cc7f02408b0c1ba41496c89b6446a486a7eb258200882c0f9}
\pessHexLine{0182c4d8e3c29705b2fb047bcf03f821fa49b648a925b5464ada46063dd31259acfaeaab6215392c2f84d4709f93ec5a31e59f32ce34bd1fd28c117e568639538a093e99dcbef5277824b26b2e724632a6af41ac41a714e85591b18869e044b30b0a09d114088f41d284294d2584a2e4b1b263b860a2344ae4946b580b09048a324405284e325011c9e80c4ac578024c2b605cd3047514446a1f6edd9e709253}
\pessHexLine{559088c2a3f7cfce46f18a8272d4865f319cb0e4e3824aa28554d5c4ceaaf7045dafd10344a476675a7f77c71f53254a19d133f605ede962322a99fe8cc53a1db2f5409098caf784d283ebce485e64544eb8e091c88b529330a3a068a48d4f8aea9528cc23e4e4ea438a94849420e8e5dcfef4041ed3e82fb4d0291c2fee04934921d985090d8640489a4366a1ac8ac6470577e1c4840a291b01edd30bcbd2e6}
\pessHexLine{f92fbf2b7a5e86268077ef41783d014809e686ee9870d625070ef7fe0c9ae5f411911858932d0ef7824317b85b2dc5fc2291ae726825d66f8173412433bcacec180a7b87d3ded8db73776b520e9a94425441c25767c4fe288065dfdc91b70ca6ce6239d54f02af3fe7e2e8d25b34808a41408514f11b03da353975a4a7bda58b9fad4d3268935c247f90496fe9f53114e87207413488206ab7de1f8524b88184}
\pessHexLine{f4d9a01d2c68595e9f34897a537de4dd0877d06617b91cf4eb619953c9a233b2a69f48ac553ee149462b176b8f9cd672e31c6a859b088229f530bd6ea4bdeb1d788e333617b843c3989f4b6f58bcf189777daa8a7a857c84a1a33e3f0773cf60269783968e1a43ac638771a56569ebdc68280efa868e3114fdb17ef4fbef0bdcacf3f974cf2af224c0c4f116f83718a37398fec5bc4d92a4e367224991dabe31}
\pessHexLine{e224bff416dee1e19da97d420b53661445a22648487cfbf57f37172e826932807239b7911d5a810696b86670c564db26dafeb09275dbeb360ad3ed3b6db2db186c03e8cc6d535c849a300e9b97ffc9aa7632cb4ca7d8bcfcaf11b9d996869a0776c71cbbdcbe057a79d866b788697fcf3e307bd64c28dcef95e607e305c7d11897a9de8649575142a3da3b6c77914c06ad4812b3ab0f90343bb5bf39135e8310}
\pessHexLine{23ac3b46c27123585a5ed7c6d6b365654abb5e3dd2182c87bdda39037cca191eecf2f7af68549afdec27afe3eed2301a587f2b3cc8f3f151f36c77247e8ef119377f35ba6cf75a19be01c0f075a94286c6c179f5db518deea00197efc1de634a6251ea41d2f6c1a7a7ced17cbecd4bec7bbae1521be216def2e0a0f35a61c610a3601be73cdc1fe9007b7b02adcd6261dfc2c15a3b5f06bbf0bc1e36d565b1aa}
\pessHexLine{48ed861a315626ded1b42e372678c7c6a229d34d1a053b69a4c21b369afd346622441a6d25ab431f9806ad3be1176947a9b8a0324506c7d42137984a32f1f264dffa7f3c558927d2b172af3d157a32f472048a057e5b22e1efcf2047609baffff90f70cef109a30ccf60f3cdcf66cc85cf37cfbf04367b48ff4aa53012ccfd1b38712d98b7828e396656c2660645986b673f90a22ce0dc35b7c85bf049dd5902}
\pessHexLine{3ff0cd0bc4e6a497636a298df7408b185291e1951133086326afb1a2f158e410e277949a7be384f06b484aaacc15d1de43edb532b617467941b24a35e627dea220c3731ac38316ee7abcbb7e8162487943a92901e66ab96d79f40a7b9c5aa9ea3206ceab17969e7fa187e9021f179b6ffffdea8579fb885ce1fbab17388049bb79fe23ba8e10ee1a3a5c7b9a43998a287d5d503f2212b7c9960e5cd52cc16d62}
\pessHexLine{e533aae1c4e4c4e687ef50ef0fdf6fbeface4ebc41c3c5b90a8389c9d33a5e4ef02496e4d21e3c4fdc199e43ab2bdd39c4784d3881a73e9277d7788bf07ac69c8cf2040f8228eb4e71fb67be3a971afd6f4c01d4d7be5a1deae8a3ea2a715b8cceee4dbee2de57a52cb25219655b4cc61ae6d4ab17ef20e57b2d32f2353a6761476e2fe696fc9fe06a066c0d01be0daa8a905a6d35c195c9325eeb414dbf717f}
\pessHexLine{f7b7a953b3e0fa979425a9461d345314e6ed797f24deb65e64e2b2ce362bf190681f4f34eb4c084cca6dcd58e5225e45446948db3b66686ebdce4987b27abd5dbcc24d6fd6678c630dd069b32c4590a644d9746e52b35ba15a6ba1f435ee46056613ec9ceaf0983813cfeae35c8f09eb9335937e848b245d334ecda2a163a6bf980d0e0733d3909e9a86842b1d9c80a7aebfa8f1bcbb9a6d8702046165d35348}
\pessHexLine{8353b3403c036787c8f4d4c52528d8ad9a799921492bf325d62b2e38a7090eac35384dda1b019bfea1742b9d86975a1856dd2adcb2e6b4b405a708024b22e5b1f9fded7f67fd1f504b030414000000080000002100cd2c5491ff0700005a16000027000000416e616c797369732f46696e6974654162656c69616e446967697450726f6772616d2e6c65616eb5585b6fdcc6157ee7af387d284a4634652bcecb}
\pessHexLine{da1bc06e6c3880e358ab160122ac092e39bb9c1539e492b317292ed087a0709f0a14e8735efcd0fe2dfd927e6786e472572b590e12c9f2927366cef53b9759999745a5e9998ab2cb5ad6c14ba9a416cf262293917a56499de642cbf80799e8d491776dfeab92d3a2ca1de7f8c11fe8c5465751ac49ac447549899c494dd3aac8a9508226524558cde546240faa28911baa227541934bcac0af8a3267b12cb414}
\pessHexLine{4a53a412aa441e4995888aa4aa75b58cb52c541dd0489422d222319ba45a45994ca88c92044bccb07696b5209d0aaaa31cff4125394bf5834c4289b22a66559407f4e0d85120d765140b7afbe2ec6cd7ac6f58f7b776b3539442511de323a1e772f67d09657551d596308ad6cd467efca1a892d7c55a5452cde8cd32c7437c164dc55f2a1674c875bb8b7f2ec4742a63f642edd4428745c976531e6d5e89a8d2}
\pessHexLine{13d85ed3a3af1ef2cfde869188bf11a54ee94b901d671555329a64827ebaa0015dfffc9fbf91bbc013e4d1055dffe3dfbce6d1f9f587bf93f4df881f4555f00ee98d1d2711532a33d6d995ed198f0643725fcb5a07c5f4a52277ba54346fa832402468f8352dc8c57b1047b57efd02cbb20e331d408db9e77901029018e6161deedcaae6ed8b991f5be950e78ff8731c04b40024ecb93a64616e2bdbbdfef02f}
\pessHexLine{98c0aaef3172083fae3d035e73ecb07a36f2b164de25cb9c5c627b1aad04bd2257b78a9d379ed16372370d6b0dd6e4fef85d910453a95e2c9672459a362def8df9341c097e1035886b2495d1e63d5d313b784a6c3859d859087dfe90360dbd5ec6314e604735cdb016a7919a897d7926528881546fe5cb6631a82ff3dc58d9aa12e27cb5a6f357be31d8375ef54d0c3914210772cc7b20c9c48553f527d50186}
\pessHexLine{33b0b55aed39979e2f659690320b8321b85cfff25f75f4d80f6a2d4a728318098b187791e4e8b4b444ae6422c8f037603963ab0d7432bc41986783b7c76c8fcdb64a74a8db63e4aaa3471e1fe9af9c989520616b433c7b3e0bebeff8d2bbfee57f8e53e440c9a11481e61d26c1258c8baa1208e7fd7ce7aedaf526113f7afd5c48f971659d339c7738666d177695811c17890804c779758356897a99e93ece7b}
\pessHexLine{18af51d2e91c27fca672192efef7a5fdb44849e72803aa507191974b6d0a09e3a3622c3ee7747247adbee03b0a6a79258e7a9968174e1ca7ace40a059b5a6f193884d95e65a10e2574fdcf8fd4f1e99466141f42afff1d77941137142c8aa9dc844c43bf605c4765995dd29b882b10b687c92a314840e5b42ccaa226ae639242ce381be380572dd4c0a3cbd3ee10b8848d0261bd9c601da7f9b7653d95195a5a}
\pessHexLine{4b0b02cfd9014b8d8ec04859ff4aac5838cc69742b62b0c0c4f9d3113fb39c6de01638c73e5eb7c0da36a8f5419081f14e799c97cc1a2c4eded9b8331902e1e300ed56c177c6e33a6462588b6c4a230fd48ec11498c499299772f85045fad9047d42201c50613d1842377732185af6fc7c494b352db2a46747a4295d3fa12217b3a871499df2f9f9809d1458ae7d35c185b11fd1b2e6fe3c2fbd56a3c49874bc}
\pessHexLine{0bc2be79c622142d56d21884a036c6cecb8ecbef6bd7b78a3b2f148189c7bdaa7ac052337625c6be0c083c65adba9c6ad59d144bcc50e864eee9806164dcf6d43d319fefd65dd09b140873203e36f5f146784f1b6798bc662a0c6eec0e2b9ebf8ca9898851f4ad4d64576c2d3a1d3ff9841fa0e6c9bb53639cb173dd85ae5c18133a7fdc664ae3c4431bc1f194c1b1676657a94c3d6becd3d66dadf405672ae8}
\pessHexLine{8605a4dca3d4cc0f959a79d3a27877bfbce42819dbba82b770a9d0fd43afb37fc1a38a6bedb9c5e696788b9d8b5bad2b392ddc8796f33639ec68735b45462cf704ec7bc14c8eeecee8e81d72ca1d9364677d5fc3ad6e7b0aec97f57ec2fe090ccee44c89848777dc03003dc689ad22c73b78f9e879870530a3b6b3160a2dc7b4d7aeb0a2b7f273d762c5460b95843c6cb4cfc03e7aae8f9b8e0871b5f1f117f2}
\pessHexLine{cbb8eb4098aef08f6ba75f967eb9c080e21b03fc45e92fb49957a2c9a4122bfa562532c6dce95e90ea75e9ede86ffa899df8e222cb7872191087d1f89cdb0eefda0e33dd19f3d4b2bf68dedb41d0ed08ece1f7743ef643fc725a23b641b9ac04e1c5d0e460206b104da769b698c2c0f5ea8ab5dde944867415a09fc359e4b64acb7a0724577628ca9ac1b2ab3436eda0839cd27c28791651d8dc4c4922abcddd}
\pessHexLine{ec261797f53270bbdf24d8a8d54d832ef4dbf5ab77d784c8d2067defded9fd6fedfd376e40ecd209bbb475db821d67a5db78104d76e7c949eb1c5c3286ec3679fde1030e19cfb9bda9d2648575e1ca5a20bdae734084bdb8b3bc99507ccd9757dc7b557b237a4f4a9a8ba3ed048d86be819441ccce903a3627f82e801b121255a677c246772499d4a63303087903847ca83f0f08b975bda91c297383f4bbd067}
\pessHexLine{84ba577dc7223afd85d04eacbd61229d7b9dce3a92d96ed474fd4981e674736564063de9375431f47e9c4373da0ecda9d5c882e332b417d994071c8305a8f2f4c9d73d8a60025c8ad526ed6c4453be4c081faaf9577effaad40509c099c3f09d40379e193b3772cb0ccfb724d6fa374aaddf63b03e9c7b3726eccf49198dab958cb26d4e48c33bbd4729ed75aadd94b315d6672f87f679bc1d01b9077517988e}
\pessHexLine{a189df0811e44b0066361f1a98dbd06743fffe77ee0e0d5a94f56f50679b2bf65d4132df39d4c3c75fc81a29a7663afd5541b35feadc08d82723d26687d1a2090d3c6d872fab4fc83cc74df6edfe3415e1311d51df8021dedceef5e89177f0b019c11d873bef27be2bfd3f504b030414000000080000002100123f1b89d8080000fc1a000021000000416e616c797369732f46696e6974654162656c69616e45}
\pessHexLine{78636573732e6c65616eb559cd8edcc611bef3292ab7a1c319d93e0a51908d2ced29896009b080c586e8219b33ad904d8a3fb33b560c0841602ba7fc00f64d37bf43a06b1e407e877d927c55cdff99d9956204b0a46177757577d5575f55b54d56e4654dbf53f53635ebd59955e9be32d5ea71de944697abc7c69a5a9fad756a945d3dc96d5deed5c6d82f1a959a7aef19b7fec9a3a74f578fae235d554fca3c}
\pessHexLine{31a9f6bc7bcb5fd04365239da6aa36b9256563b2799961e5d76e244fa8de6ad2b2900ab792589412d99894dbd9db947953ace8cc92b145535361a23f5590d4f88ef53525659e9156d1965253d501553995bad0aad6b18cd04ea58dae30582b633dec6a4aca9ab436456a22531b5dade819ced25e9c4cac6d2de3d4545a8e59e41506769a2ab3b114e576c722b95dd1f29ee75995e9aa509176c69818ce59c6f3}
\pessHexLine{f2425baa22fc13d36fcde60f852e559d97959bc0924ad7d094db28cf704bb586352a1df1264ee461aaaaca442af5bc9d2a8d08bc3aa7fbf46c5fe84fbea18bb3387e9867d9399b8bce2fe9024a6bcce1b7e7c53a19df794faf9e8f967692cf2f6921d6c2dc73baf9f65f74ee63045ff8f73eddfcf57bbaffc0235a34d6ec56f0580d73258da56b7af06b6767fe493b7f15a93276db76be5d447963eb8a95896a}
\pessHexLine{689b2aff0b94f7523b37e4d3923e737aea52d92a018868918c944064f1d37718e0fb6f55c9133cd86bbc79f34fda0504991d7d4209ede08cccd4870603388ad2ec001cf6795eea8caa260bff47b3dd879d882681b12af2a269236231512bab7d58ae5529e6832e1c7fbd87a2c626791a9fd40689ad023ab7237b1eeac7fd9d35aef99c019964ec32beb3a5cf48a7c0fca7fdce04c867055d8cd55d7a6e342caf}
\pessHexLine{e862cb5ffc836d05f066ddac77604d716d38f8f1233078d4c372bcc5d4bf8ba3f77658f2a7f7c78a76a76bbfbfef811d6f53480fe408f47fb06ac00e0c61d363e6554591eec98dd84d4965926214062c736c1bf60e70381f78e018c4235894f7a157efdf0dee386af00507afa32a7aff0edf0adf5835413c5b95cd6160943754052074e30cfff7618c8564bc3308a8bc11b223265d6337ed3eab7e22c4dc95a9}
\pessHexLine{b710fe33e9ac8033c039724f1ef90d8b231d1928d81a32db6e16b63441779355a68a50c571a85f725cc35b80ef884fc726e8edf6fe1dc8f40b1d9998851ebde4014749ced18b7830832335b6cbcd9bd7848da1840570d50ecad747267d2134e156b19d588d458dcfd974494f9b35e2068680653821c1ef55ad6cbde43cd8312c5c69379a7323d0c152357c6d542a3ec6622475efac26bdd3e59e720894c34c2b}
\pessHexLine{df85a6e6ab01261529fcc73bb01b386b4b4a055e2ac97d3d8ac6d9fe230d723ab64794df67914938b6f11b93f2614328ea021251c85f083909c0c542e01740d2b844e60ff965c2b9e7ad0209d87611bbe48583be3b7a0f607a314058c026a6bfe8cf1d74bee9c279ed7ec06b81c42f46c218162dcd3a909d671c392097a5815a5416cc00eb7d18a90aeed9e25ceea618fdcfbf3bc807935b8585b91c4dbb4342}
\pessHexLine{06cac244e1a67c9875f8b52ef3c0813ae879e1b2a72be522b335107b240eb91010f65870196038e8a43818886231801c2e6ac55eb0e06043df5f55fb2c3b9598ef60b0d6c4a115a0dc5a65c8d96f5effd0474c5b6c6008265c0cc507aa8e314edefaf44b5a0054bd400fad8edb0720085b6ff32b9aef225b4c0b9cb77ebfd5db1e92eb7debc656c1a583066c52a4fa7ac5f70c4bad405f5fe26ff70d68a875c5}
\pessHexLine{ce1a70d1efd4f3267b984d2f4b6c93c960d54411d99e4d856f9e09c794252ad06585a253a3043112896b288db950af47257394eb244148a22a9ef2420fe4d0ad3bee9e2d4a1987985120d2cddf7e3c5d3f393dbe2b014ed47faf7f384220ed42a08f9dce7b7c8eb261ba4fdb9574679d9406db3cd532365d22c32150385dcb37139fa4911c35941ddb92050768ab966378c416e2260e7c4c8592d759035074eb}
\pessHexLine{713bbc1e39e0fc4a4325f2d3770e47525a0493980a8e5a2738a63f687592901b27da8edce8f7aa8663ab7ae014678bd01d069d20f250988153580ab50647d06df7bcf582d0dc1fe52eff62f33cd31be51f56ac317add105dee36dfe456da5ed01b4dd8448a9d43004a8a68b820459e2ebf046f3e02fcfb7665e7fbe35cd50cb5e26216052d27cc0a48c7c78ec8c7b50dd338a820368017fe6aeb9cd05886dbb7}
\pessHexLine{ffe8b309069cab5902c5c40b9701f0c114e1fce3eab071fee957707f0e432c718f812f1adbb5f8e871f3427a66bd948e7988436c8c32ad12f6c0c0155fb29ff5c0f7752e7379198357da5782f60960c42ba2a6d26dea99b5831fe69f538e81cf86e3721971d0979dbb3ef28ecc7f4bfd3ea203d79134c1cfc0111fa69984f4f1fe40b0263d42d372c970321cf6f2031763d76eb58ac26e966fd285b26394c3d8}
\pessHexLine{7105876c25a079a2e042941b0c04f1f304418313e401693f7b173a028aa2d33747c41d481827d6a72f693173ff10a9072868897cae206118750e4951046d4ee4a807c7dc3adbbecb3c32ec1ea2b8c6decfd5cdafdb5f3898e119e7deb7b06ecf9f4812eaa4db9cb4175b4d1bd60390b7d899a0fd10efa741e520b56b1175bb540fbc1e766217632d9862d4b0cfeeb13915c2474c3f715cff18800139cf59b939}
\pessHexLine{b668cc45ac6054305f6c6019a1e5ccfd60f0b7c4baf5c61b4cbdbb99b28a5cf192543d2c4a902df3f1b59d0f1727d2c7c9db0ee03ebdb2557d4a810bfade29a373bb43baccd30224a0cd102f3cc6c9a7bfdaa8cd184cde499730d5cf6c1134ecb8d97f4893300fe97985e64ffb85a196f7fff8f934315cf42de054675f6ae557617d95b79cf8154af5d17373531669e3b2e5881a5bc42dbbf23b5568361a1c04}
\pessHexLine{664c35ca276fabd2046c5b0174153f08748fe0dc09107623aecb8c454bcffdfcd2bda497ba2875851a5e4aec59839fa790e477185c67add6c615431fd3e93b123e5deb0f2d7a27fa18829fd2af8e576fb7bd04381f32f30e05ef2971b757df83dd43bd38548fddeb226a34191e7a2a29d6ee4649d71cde9b29bc73e5fc4972d4fb7c5ca774da4e3376efeac9f9a3f7c15bc26c0079b9e734d7ee8cb54d43efa0}
\pessHexLine{9790d1cbd1cbc274fe28ec42558702f350601e4e8cb37dec79dac6fce7f4ff8ef92f504b030414000000080000002100cc4ddb2c87000000b400000029000000416e616c797369732f46696e6974654162656c69616e496d706c656d656e746174696f6e2e6c65616e25cd4b0ec2300c45d17956f198f7b3860a89315b485c172ca54e143b52bb7ba02ce0dc2b7b2dcdb168cca7894d0f51715e1267897a2f7b}
\pessHexLine{cd7c889f21cce30dcf9eb21058bd9da845d4b195067f33b6cb21fe21f8203683c55fa00d10a5dc57d15710379034eae230dea3ba900db04e97a8ada498247f9f88baa2b195de88914ad7d5268c73f800504b0304140000000800000021002c7c297510090000e71c000025000000416e616c797369732f46696e6974654162656c69616e4c6f61646572436f73742e6c65616ecd595f8fdbc6117fd7a7d83e85}
\pessHexLine{946446d2f9dcf69c4b70729c3880cef5dd150850e32cacc815b510c9e5ed92922f698136080ab72f450bf439401120ed27e87b3f8a3e496767f967494977d243815ab648edcecccece9fdfceac799c0a99918b8446f78a2bef0b9ef08c5dcc58c46972cd94c8a5cf6ef837acd3f9f8c9cfc8973463842601b9cb673c233391278122732149b680093fcb694458ccb38c05648eb29ea45204b99f115fb0f99cfb}
\pessHexLine{9c2559c7e7d2cf79a6fa2415d17d22620e7c3c4129ec7d1a01594622ae32184c73786549982d7021b662f29ed028126b5823cc99521e79f27127a1315329f51979f3f2e6a6b99189a001932f84ca3a226509513e3c0232e6e1af52266926a432137bb7df9cb9903c5bc42ce33ed9b1ced73c005d1b13af69c657ec220923b66ba517b569544b079a2c5970837a90ab9c26591ebfa141c08297ef999f675c24e4}
\pessHexLine{8590acd4b51a35ab7c2d64502bfb468a50d2985cd3b59e988005254fc24e2711892f6230349d458c28e6a304c5b2a948718998be7fc5a8cc668c8286c3d381fed35951c991e3db2589c919d97cfff7df11e70ede600f6449367ffc9b1e73c9dbcd87df13de7fcd7ec3a4d014dcbd254e5010c635a143b51824d63340c25d9cfd528a3c25776ea713b039013bc9fb31c40f7126665d979c9ddb11667c30214ec6}
\pessHexLine{63f686c2ae59c62490f746a72e99b8bd932ebc0e505a82ce311c0d79cf80e6e9a037ead6eb4d7aaff318ace6dfd039fbb58470f3a8f66ac98de21d8bdeed99c1de335c8b272a9339dab7a5fc5358ec17a0123c3a844cba0efc1d3eeb9d0c065d94d03b85999f0fdc772350be3784ef91998091de49f9de1b0ecca6c0d1e90223b7b18abdd7496fd83b3dfd65d7690d82c06e43cf8931fa0ac3b3216e38ead60b}
\pessHexLine{4d8c46270317e91122d443cb9f34980bd64e2af94ac30c600104764cb494a9984f531daee4db159955a1b680b715d9fce947327a3773f50f4f81301898f5867abdd93dd892a669744f200571721a312f4e258ccb35790b42a72af7fd5bf8bda02b46162988197c02f20c3f0094e2a034cfb42811b3906eab88aac156c7e5569d857e1d83226092cd87bf403ceb50061541080138cb2036417e816b7724a8c6af}
\pessHexLine{f5b849e6cf217613a5f3cf817485cd43fc9764a9266b624c1198c8eaa592f91c79c7c8735d98c9d10e8614fb898cb7469e76adb1133396e2888eadca9ebbb547ebbd42e5c1caca1e5d483decb436352d4e8f6a6fae37aa38348814e3da88ef70bd57deb022d0786359d626aaa4e84069eed2b8b4e1f8e785530b9e3928096c600a14690c51b3a98558ebc83d4779bd911e47febe1608c00cf21221e36992c72d}
\pessHexLine{c90b7459051f711a3159c2b6aafd5585bab10f6cc0a83ed311cbe04c6564f3c33f3f9bf6677dad6bffb3e9e6877fc1dc7ffe4dfc056011db1f3cb6293028f6180244e5c95c44c14101f69c048ac729110964d9dbc92da119ecf5f9be5c513e8dd8746df0f2d08441a6001115e28a50e21c16fa6ee17febc0a883d67d24a28f4f33cd7189b13e81dac513f32f1258c6d31550317bd59abdab66ebfc29d0446f74}
\pessHexLine{4c16e32a7e36dffd01d30b6c41e534079d880371ea5a04dfe1961a8009f9009f3a710cae499af88bc20bc6a26949118b44802f1e3f4c5338ddd0ba479cbb95c94919625bcc74159a176d18f3268528261b62510cea6cf25e7f702cf44512ca724388471fed46260d239735784036eb58a6e4ed657fd24737692da6da57b72457502d15e25a5875b54bc6d563322aaf047c3ed7bc5f25990767e4c54c414ecee0}
\pessHexLine{a822cee5d9e6fb1f2141aef0090c56b259e4f078415586d9a7a555dae92acb29a43c29a4b8055709710721e3426d07d7a2b264e0af61a108f244d2c864da8ed2b8a840bdc0c70484f5a1c2b262c2da9b25aaffa0a4be65856fa0bebcadc36231d49b1f9e6988c1c3ffbca80a4800691b308b72a0290716e5609bd2c6b9cbfe95413a8553a5a56c920a74fa357cf5ad70d7bf6f5b3c69df0068b72e364ae0c464}
\pessHexLine{2d0e85c32b0dab23391a399dbd2789c9fb46e17c1cae3e5ae51c0fbe8f03a8dc858e3532ca085515e108124f93c0b7a19ac2c7a6bc33f54c8926ae3db52b4beeeae907d7a809955f423d6ba074633fba597aa81d4941c7f6c1996ad76ae71ddbc76c23f74312a0c52ca6c758e57992aeb1fdd5d2acb44bf74277b148b4afa5b67a6d6fbd3dfd390f79568284d47511eec3eab48b49adbe07ed0e24390a432dec}
\pessHexLine{c82eba6ed4fe25f4c90100b859b109c62da46f25f6a47fdd4ff7a5b6ca58aa8e4dedbd170cde5ac825719667e74b177c7e70c2eba868f6a7ffcb5ac9f2bfd34a58b78a0743f460ced86958b32cc172cb5edc03bbfdb56e11caf3b988ad49b187f641970173dab34ceee9c5a15b1e7563fc5ec2f7b3d3aa332a5af3f2c040afd7485e4bb7c2e161e7f55bb74371ca218badd83554db61b08b54174ffaeaab558a}
\pessHexLine{989f2a8fcd2fdbf1b7ed2eab3461d759d697120758a8beacd0b642750fbadab0b0c6e001f9e4f9a72d27e9de3f7d37422794f720d860419faf4b181324f098eb76848cb6f2716f36e2a5c4e1d9e8cc58a691782c446437f8c776e80736ff0eaa57a339f068055c8ff2d08362255258bfa05dac4ba07da97c7c8373d0d1bd3629db2e3e50df8224342490c72cd8da4ee56673af67a27a8a1b0b3dc0605611e041}
\pessHexLine{69c6e04b65c6716decd0fd34a22c71d667e76bedb59c47a872b5b231a316449c799e104ece3f050fb7ea5fc356086b3297947e1987711ee938348fb96ed74ebace1a6fd85c50ada2ff682f03decf551cfae42c9afc62c7a806b87a8ab56854cfd72b756d520c0b24f66bda6342ca2c54d924d4007104fbbabc732c743bf4104b2d48685a40fb1c45efdbb1d6d7b719a7483eec6a5d6c21c5c6e0f48f7842f5ad}
\pessHexLine{797579b808bd0c8a0855d725556a75ac9a8546d13414345264ce2548fc2d61efa99f354af7ba8eaba6ede3bf2a5a2b3832b548755bf6ff0748c57fe6ec0800bc32d6678fe75319989b98e216d9c6a3cd879f5052bab857dc2fdac7b634e42eef9477a1990948049eddf66e26f24ea31f55962080d98785e5da020e2030ccb12aa4b95733e1549a6c8ad668704ff163cc57865c157485f16a587fb036b59ae0dd}
\pessHexLine{c7a2a3076910e841fd903c84da074c3874c9c81230da8627c3db862bc86c58ce6d37c5f57d62d3c3c6998fecc13ab475828664f3e77f58d23b0cc01efe3dfcbf7eff05504b0304140000000800000021006798ab72e8060000c01600002a000000416e616c797369732f46696e6974654162656c69616e4c6f61646572457865637574696f6e2e6c65616ebd585b6fdc44147ef7af383c614bae9b20f1d2924a}
\pessHexLine{6d6868a55085848244b45acddae3dd696c8f33636f77b9483c20c43312e209f5157e01eff04ff24b3867667cdb7837171095527967cef53b973933222fa5aae069c1b2b5163a3a1285a8f8d319cf042b8e254bb83aab58c53db18bf09415173cf994335d2b9ef3a2f2bc870fde83cf171c585e6622153c8152f19229560959005ff1b8aeb8866aa1388758e6a5c89046a1a007092f7991a01460c53ce35e2c54}
\pessHexLine{5c8b4a03312eb95a43ccb22c0451c4599d88628e5fb8ac795f4564b493918265e26baeded7de12bf1251ad21cd18326994a31499c63430d0258fd155a940a66817bf668c12d522e795882378f0d02b58ce75c9620e27cfcfcec6807b6e9c445b3c8932e0b39a15559d3fb580c41608b778d2c3c62d9dc95ac5fcd0faded2b124e1492bb8597e55e75c89d8aa1d6a2304bf94eac29aea564f656574758206e61f}
\pessHexLine{4a9ea28502bdd6c39dd78548a5ca6124fad65eaf900545b3aed82ce3a011d21680c38c698d8e679ee6d554964671ce562f3853d58c3354b6ffe11efdc3482961047c7301393c82ab1f7ef90efc4bfc42cd7001573ffe4c6b019c5ffdf43d88f015ff8a2b49142298809f38c2bc23f4198931c4b483242230bb9f2859977019781e9bcd145f02b9038f0e8c005f1baf3e1698d49accf5a54288913c68c88fea2c}
\pessHexLine{23f2533e874bf8fb57782665e6253c8554cc90d45fa2625343e01b5ae4053f9628fd91a10dba7da3ba15821b071e405a17b0828327b004df5f45fb21f106e12afa006d963926c72808a2f04a259624179359625d5a83a6ca057f97656c85d5d198e7a7f869ddb370fe8696a161e03cbc24a6a25232a31236ac292c0330920e6073cf278714399482afac37a4c4c95a1a3ef21d666beb3e5f55b0c2cf98696c19}
\pessHexLine{2b788b85883fbf85fc0205cd4894dd9ac1478f9f804ab37b019399f201bfb40977cdf153031bcb0e31bf33be8ab0ea902db855848770d5583d0cfb583900aa5bbd23441a9b3336c76c0de74ec6949565b60eb7957b645d0d870931b9176a4deffd1f60ebe316448de20e40ff06043b9ead502ed892c3827e0e72e2d2846ab701c8addec2f96b4b12990834e84c8055b070148bb0a171bb365a083f750d6cbaa8}
\pessHexLine{00d17cd6e2a91a3c8d9dfec85173a2e45cb13c32cc5fb0ace66832d61b901815ed4778f405f45fcdad960283b2e4c43c54d5f8d4d6fe5890365736fad4b619226ac16c2c6bc381e7b33447553f32d8ebb0c7a10df4b11feeb996d7a41f499bc652293c63864e8cda6c52a9e7766745ca328ae2b0026d185aa200f7473a52972ed8e5e6ea0821f0af25ce982ceb5be39a71ccd6317385dc591ade80e794c00b5b}
\pessHexLine{0443a49d56aae6b6ba43a37c02b5a6416911e9759e77183609f85fc0483a0d8afe0e187b5573373c1bb6ff0350a7eb8e985259d1003a0091ead575e1172c6139534984e35f75ccd38aaacd8da7ee406e878b20a2216a379256a328341a165bfe7ef424f5e397ddee9d6a39e315d464fc3d6c47f69c55f102d082f6a48eec68cea93fec2842bfc66e6a195c104e3abeba6bdf3b12d0b153ec4e1638151067f7c3}
\pessHexLine{98dd191b1ab5983f96095dbc68994afa38ca4409d85d9348170992f52aa74576bc7a6e8bbf29a87e143b875004d593391d5e0ee24c69d64bff2d5eb5761b414db9d95109976856ea8d0e3d1bc27e6f0d379ac4a41bb2cc79d5de2136dca701f258e8ea362050ce214794ca2cc9ece15d93891886add0d4413f1ead19dba27117734c4c3ac7fa6ab50989bbbfde2712ba170a5124ce335a9ff3822baa28ea2acb}
\pessHexLine{ae760a9111108438fdc4ce68c2472c62813bc6da78819765bed5687f7b8605e8cfd4c8a0e16424af43b198d87d8a79330552ec35c7a1fe7e5d02fc0b5e6d812bf0aecd9aa4692a539a2cdb71d068c78e655bc701ec8d9d287256311c0eafdefdaec2d9d5bb3f8866359c996d4f2769e136479a09ada99e197efdf5a73dae385d4b4dcaaedbb917c3b5dd3df0d78da3072354dd306a865febcafab1b5f81c1926}
\pessHexLine{6db0f8653804d8ce029af279caaa2e6affd25aeaac68ac03f8269b26ae7c181661778c6f4f85a892c7a2e04c3dbfacc5129b7069dc08302bdbf2d62ce75313f0c1e96a340d6b706762c1818375eb03467b50dd52e048caa9fe3d9532cf245f8cc96732d01daf29b16e1cea6e6bee9e1fb658789dc915ffe8fdb22913bca4d04d6846e53e4238bf4ee8ae2bfd7936ecffe8ca21b60946d44da14efa5da97f719a}
\pessHexLine{6ec41bf630d03435de446304f6cab6c993c968769b3b937d4e692e812e8bdb9be1bc5d34f73d1bc0e1edea959933cc0ca82deed3e5f076150c12bfcdd7eed9d37f066f86f9bad9a33754dab7bc2e1b63615e9ef070c15464fdd7c34399707813dc26e3072a5ed2459c9e69ed4ba96917ce1663ac4b69e3d4e6b11ade2829bc66e3b479eeddb5d55638a2c88b84fe6ef1b2fa0f504b0304140000000800000021}
\pessHexLine{00f21bb13b1e0800001b1b000028000000416e616c797369732f46696e6974654162656c69616e4c6f6164657250726f6772616d2e6c65616ee559cd8edcb811bef753544e96028dd64692cbd86d60c6f6c6019c8d317612608d81c096d82df6a8250d45f5f47410208785b1b7044172decb1e769f20f73c4a3fc9569114454dab7bc6bb492e998bd564b17ebf2a56d162555752c159c98adb4634f1e7a2148a}
\pessHexLine{9fcd782158f9522c847a2bab8564ab893846f9a25ad5a2e0d98b8acfe72215bc54dd81b7afdebd8b2fd8cd9b8a655cbe6373fe5eb2944f269f9dfc0ccea02af98928eb568128155f7009b51108f34a82ca39c8aa2d339e015bd585506dc663788fcb753b2b443a49abb251ac540d30c935bde1568846354ff5425516b720dbf244891587352b5a246af4d65cf2eb969729eeb3f22a8693cf26255bf1a6460d8d}
\pessHexLine{e603338d0d9d47aa9a97d0a4f84f06e762f1bb9a4ba62ad9980d34d912d2e717ed8a4b917a9fdda6e732bb443e22c23f56327b53dd2071b9007baaf79f1672305c705f7886046752a87cc5153a749faf77aa19eefcbe1418a5d5a4e12aa96a25aa12566cf39a33a9669c21f5935f3da6bf3b04173c7dc96b95c32f707b32593329d8ace0f0a72b584109a7b0fbea9f7f86e01abf501c5cc1eee3df692d840fbb}
\pessHexLine{afff0222fa827fc965451422bc8420b384ab9e3060c44613d30e928850effe1ae154c3753899647c0e598a646f9990703a85dd37df05c11bc44d5ccd3f2f210b63846276bafbeadbf0c45bbf36ebd1e3e84934bb858ca722e3bb6fbe371c45d970a95ebe80606b59a3320201bcb14a96f87b63b72ef8a2a18553386f4591a1ed6ef5743a0128b8829454ab71f985453a526ded9ea23d44ca3e86e22d3ae83d6f}
\pessHexLine{140428344e59a3debc82344e2bcc9f829204350a914d1ab31a239e41a0dcd738c786173c55da592a96bc690b649edaafb81073d447f32703cdefc00ab48ced36fe4d26987d95e42be7af24ada444fe9fe4b760dd6ddac87f4b2601044b0322a4c8e9736dec9d2e71a1edd9e7f4bd892f788d466874afa1c568181e2e925b731a366167ac772218a5d356732c35b02633e6b09c3ea68283a1035e345c8b99c2ec}
\pessHexLine{f6014116d986760f87f113c080bc903a676b0ef903e85d5048872e989d594bb4dd5b4ad02573b181380e6385d5b4817c193a61dac0015812d93bd100634fc21602df274e1bf2e2bae7adddb3d9633a0e3e0a31e42d1e9637f0a133581b60082f8129e4d97147d41ff6539f124eb77b52c340eb787a502af67eb8e314f24a4bfed42a660ddeb2e682fba0b4e6a46faeac79b95bc385d96d82f8e11817443de1f1}
\pessHexLine{d9d3e740e7197ce8301ca5918a30d891ae4756b168c44b517e096d43171331d7952ff52e97a076097827878f95baacd128a90af22a5c8329ba73515eb072c1e12ab40916ccdb1212983eefcb984ba26086d84b733c8d1d03d43067986e9490fa064411362ada79aee2f555b0afdf78372093705040033ce387ccc426ec2baac378686f18c96efea03b0e7489ab4aeece412dfce260449a0a71c01083898cae7a}
\pessHexLine{dc5a7a95d4f37f5f4c0fc661a4741e2b9bb626fa31ee1433868f96c623e43ea6356fe4ee7cd5d12e8755f27f8c0f535d506820ba4e8442d741c028af2161531e5b8c29b8d08070ca43976759d3a58db5c245eae1d6a0cc25d65610c3e27ad030c3bfd732181a10fa682273adb7a80d27bea38877a2f5e5047e89da67efe50f31ed9365baf43c44f56af7f16f631559eff30dd380260e87ee9b4eadd7c477bfb3}
\pessHexLine{18cbe8a1462e7d2ddc8fd84517a0363fc1004cba089b52ece1fefe4adaa13eca1a2cbfa44f8791d793492dc59a293dd8e824a79b39d1f16a4cbaeaee76f7f55fb1d1a56e5803d46c5febbab2fbf80f58c6280ebffd5cdaee9fb53df063ea98b161d75d6e52578d41a0301834ad77ac97b540ea7c3b346c7de95b4f2200b2e01ba5410b8096a39bbefc6d959166892897181fb1e62e553053349b04b723fd196d}
\pessHexLine{2f270e2428290a3a4161eccec7fc3a11f339511ab8a039a47b4e9ae3a4b8906772a13b298a611eb93d5a22f572ddc777cec6c824ebae78779571dce99303058c0485b161323d3c56c5639532e803d9d741e368fd53e7bb5570ec8c0565424ef3dce941c8f43a83de804268f182ebfffe5757b91c4ad1f54672f46a534b8de4284b3bc8e6870ef50438f89fc05996e1e8cc0a1e415a88baa62d463d100dfcbafe}
\pessHexLine{29ea576f702c05b28794a69256cc586ae674ba5cd15bf2968273fe63da0dd3931ebaa22c915632ebdaf377f4cbf5e801fd64324eddc2eaea023dfa04825ffefc1cc71cbf9c688964aae136de50128115393c39e3386873d344fbe538b0c483126da4b886534bce797a75582e26bca0067c6fca1dd44aa3c4607cb4a5e4cef0a2a5c555abb4d7f538311835add2aefbb20abbdffa78f76bfbe0b9d424a1a7f0d6}
\pessHexLine{0d4a86a56dcd7a897e876ec5fa9edc761df9d6757561d7d869ecb9d6eefc7073f76cc4abd4ed696dfbf720cf32038340fb4ebbea01481b6b9e2840ba97eca3e06a9b56dfef13cfffb39da249cd4e97f3635de201d26113e1b9bba75c8e4cd1ff2709bdff2a70273b7f6ae29ba7824fc96fa25d3fd21131aa98e0dd79031899520661b2edad3bd58c86aa47ee8343b6f7bc601b37ab1c05ea68189dc841388701}
\pessHexLine{1b9fd85150f3906717138cdeb4d1a0908be9e9c5f3f1f1a797bdf0390123611c544163c0a33b2f2d23b573f8ec72a88c92e609ce29a621f49f2ed68f2263cee5d343cf3263ad33529b364f472ffcafbde93ce04ab1f3c28fbc56e892f3f1b31f0202514201c8b763661a00444d5eddc0fee981aad886263097d50ac65f87baf9f374fce67af6f4b937d09af0e9da1cf515fafe99278d4cd644d663d136d23aea}
\pessHexLine{b72703850841611f06ac4a11f6ce8992adf9d0f36df41bbc2dab92277c85b38abaa9f482ee7069c5f4bab88d2483f72a8ac27dffbdf303504b0304140000000800000021009c6392e6fc0600008f16000026000000416e616c797369732f46696e6974654162656c69616e4c6f6164657253746174652e6c65616eb5585f6fdc44107ff7a718de6ce1ba7f102fa5414ad300954a55126825a260edd973779bda}
\pessHexLine{5e67bdbe5c8a907840886724c407e29bf49330b3bbf6d977bea47fa0555b777776e63733bf99d98d2c6ba50d1c56a2b86e64937c252b69f070868514d57361e40a0fab45814d209de48be3d3d3c46d3c532247fdb45aa16e3008eedef904be5f2254761384966659a291192c84412885d132c306348a42be2181a200b3d488a095a133aa6a405439ada1d481746a4155a469268d16fa1a9ab6465dab465ae918}
\pessHexLine{aec80464050a122aeb429a3647abe34ae9d76468211b435a12b87337a844894d2d32742e8c1c759e9c120a0c548d157cd78acab4e5212b9dcbcca2eb165f68ac851e2d1d318423a9b3569afe2c87ed15e1704687abc755a672592d9cadbd211fef1c299c13148995697a6dc522a814692bebd6885981d060c6c082064daa6a8bb114eb6f506833434127ef7f7e8f7f6d099c60f6046b0ae667b41d042b4a9e55}
\pessHexLine{f7f36b28e1041ec2dbdffefa05c24bfa2250f01adefefe27af4570f6f68f5f41c6cff147d48a2564740e61ee05cb8d6028588d15e61d129191ddfd5aabb686cb2808c46ca67165e9d24058c3e3ce349d9ea161058f952a2278780061a1ae50630e9790830027cc425142c1c54e97117a81e6366d01c089b8a264e52efe896a0d45f4b1e493b35616c48e81a18d19089d64b30ba343b01245dbb9d399bff0e139}
\pessHexLine{b1aeccdb0a241c7c49284ee5a2c29c812458390385e5e62b9953760646480b4176c47da1d5428b3261ba4851c0058536086a2d575c78544f4a630973696e80011709217df4e0a7fd066d9c2e12d93c3309d523956b1852bc92c2a4855a3c481b2ce6a4e884959c24bcf4e9fd2872a22991c90ad7ea8abe53fe47cbc5d2507caf21c74ce618917ab0ff6fabb92a72182299a857bb915cf1df5f802a7121a288fc}
\pessHexLine{eefc7599197b3ccafbc87f6b9b037fd8f72d5f649e0cbc07a1e3e64eb221ec88b6cb03b0bf42cf83cdfe450407dca8f22d66b94c303166d77458d475716d11738fa14a9705eaa4e15e95e2da9084ac0c951e7fe92b38bbcd8718e65a954ced943a717e4ec7f2869a3b755ab273661d8cbd37b1031def2b8ed8b39f2b9a41a79968ccb3e3730f657cac51adce30f56949e977575a6923e6b8138528eeb633a535}
\pessHexLine{f5b51d09b6b314346b8846142e63a9d9af5d51768d0de523d8c36917e409ba793e91ae4168768a33a618bcc42c51f3a7954969ee1d91fbdd22c5ef59337b92aa39f91f3b86a778991add32b898339af07f521a58f1767e5d6aba1e4293cc96aea731a1b6b4857ffe86703858fc084a1c576d65401db198657c10e438072c67d4366f288b357d3a8b270f0fa8366a5ffad3ccf2ea3eb03076cb629ddc8fd7c983}
\pessHexLine{890626ab0b9e6e94dbfde0a9a0dbca8ec0e4e946dc6374ee6cf5f1bed05c19ade11a96d893c88e9a1b1c4f37a098d14bdbc4dcd18ccf66aa5ae843bd8090bbfc1beaf210be49ee4378ef21a7d0f64745048960d91f94e40545c152f700aefd5707d35152c0d9a63627a740bc97aed6a0e725b7e452e54c4c354f0b6a97764c6c6294d2386f1bbaac90433dc2e5c835329c270dddbad8055c0baa54bb44dd0942}
\pessHexLine{ee0cfcb1a469bf5c3a06bac176db449e8eba3bfb016cebe702ae316bcdf6481e97c08a3eed7510c27125dc3c295ca7fb966fbaeb842fa7a735914318a521b4c027105b1a795b8ea7db045dd1a0b0466f170ddd5510bd1073ae1f72ccbdbde3c65ae928b67f8cec77901874de4f2b8d735961495755eef21ed3f1652b57ef8529dae7660aab4dc1d2976fe04ed85eff6e726226e8a5930adb25cec72dfe86037e}
\pessHexLine{d6d9d9362f1c919d8e0f25d2f486233f4769cdd1f9af88e6baed3b916d7207d68312727ef773f9630ac98770cbd80ab8bf7c30957b26d3296e3e038e387b9e1f5d2b883771491d8389b69bcebe15a37397fceed53a765fac6503dde3f59dc2c0e92ed080aa1bc62dec20e71cd6c0ca8289185923a147ff8ad2ffb4ca714d90e7bd694a5505c34b817fa7275ec05a60935834f6c33364dad62af2970777471abb}
\pessHexLine{fcdedef691db58990b86d1690a2724ecbde92681b18ad5f029e050a76fec1375087d80b4bf5159273a7a7a7fb7ad84acca4677d39d374bdd9dec795ba296991bcf494b73997f88514f90399c78de74f39cbaa8be7ec9c37ef878b04c4fec1d60d4bb07cdcc618fbb50c5e3aa751750eb4e772d8d09426a57ce3d2771fbadfa514047b7aac91f9324baf54a5db26ae84b9fa254295da633d556f98e013b10dcc5}
\pessHexLine{c8397f8bfa78efbe5d89b9bbc4d85f7d76a8d413f1e3d86449bd45a621916e6152f7b6fc8ff914259b2aea89653397892ac3c277b9bededbdb9afc64c95b1d2e00fb765db1b5d141bb75fd85b37dac1e4e8d2e4bf1541fdcee9e9d70ffa8c4cb9b3ddb97cd3d2d63ca8b519dbad89e8f8a8431bc271dfe4f32447e6e0efa69fc83b39ed8b9d9071184193c07a87eb0caf9cf2d3f7cfd17504b03041400000008}
\pessHexLine{0000002100f9155f21c30600009514000026000000416e616c797369732f46696e6974654162656c69616e4c6f6164657257696474682e6c65616e9d58cb6edc3614ddeb2b6e77523c569a475120a90b641ca75d1869300e1aa0862b7024ce88b624ca2267c67651a08b2268774581aeb3c9a2fd82eefb29fe92de4b52af99911f49808c445edef739978ac84b59697851b0ec520915be1285d0fcc594678215}
\pessHexLine{879225bc7a53c979c572cf7bb8fb191c2c797509b1cc4b5609250b60450289580a25f045ce40a71c64c1772b569c41698f8250a0d88c03d3b4efa152b1e40928312ff067252bfc47243a1d8128e26c9188620e72a177e58cf4cc3924972c1131942ca1bd10761f7a05cbb92a59cce1cdc1d1d136c7df914a4f96bc80095bb930e8f1f522470fe2ce63bdb92ff96c2662c10bed968ec8efce32bdbfadd0ac55ec}
\pessHexLine{ce37aba4f31dc6732857b88e61f4fc7a29e6a256dcdfd9c78c8a8c271d4bd6404fea4525749a738dbe0f176a5d71a350798aeb48969a4a95b38b6f39abf49433ade0d1179fd39f3581098f5ff252a7f004b73d6f892567d38cc34f67904301cfe0fad7bf7e06ff1c9fd0269cc1f5fb3f692d80e3ebdf7e01317acd7fe0952409119c809f38c1bc15f419a931c2b483222230bbdf547251c279e061b7ccb0e19a}
\pessHexLine{28c602fdf54b6b3d80677b1e80ef4fb14fe214ce21010625cc58a678109aa642253b1926a462993d9bc42417ec3c32aa55cc30efb5d6714f2fedb1caee1d99e7309685d2acd0e0e76713ece747e03f7d300e826067dd47e78be715b220c02cb4491ed9b47e197393d620985e776727b083605022e1efacf0a1503a94b35705c61322b01223320933397fbcf36407bd7dfca0134b9d89f1ce979e87a09315cfd1}
\pessHexLine{c02a9aca0542166d9f3696e10d13d5d8ae0f448195c2c3dfb36cc11bd5a7c6e9e9259a5e14339925508b50ea4acc39fefef72fa46cc92125597fa09bc3838bb20a5d91c03f7bb6771634750a42e33212859f107e70112d9fa36e005696d925d282733fca652121355b4ae42532116e1f1bed9660d6c23b790e32e773661dddaa6da8b7b63a1518d32e1b6bb66a535e89ecc73487ba2aa66a755dda0634aa6cd7}
\pessHexLine{b9dadca71d83db459aea655c434c6fb79c4051534b2d4bf097b5a33e961696a11257fcfaf78f1d1f636aad25ae3dfeb1bb6aa185a07dcd7498e9880e468a6733580661c6438de95676b794ab0853433f9598a7e8d0f4120114232a0248c99f3835f361284de8428c52fc82c51aae3ffc4d9e47468bab512bebca138ce00e42d71ffe695185f5ad2e5b5c8d0790b50d9c983d73ba0facf11668b5627d70b9ed76}
\pessHexLine{9475083f8c33515a30b803e688cd46dbe6c631e79f0b636cf1eede5ac00fa9b8229a8fbc9bf63ca67525a60b6cfce34ca22d1055c593452c90154f6082c3f23b426b3b603780827cc82b6c181ac9fe95cb2e7a2a1088176eb614f87ee1b6267caeccc2b2de7483e7a30dc43f450e5db57d4c755b82d1b6776a16889d4fbf9ad033c9d56c8b3dbd6a10da8cfe1579421ebedc872bab062e024453c251ed06d828}
\pessHexLine{43fb35d20ab8f27a9c556b1a8d17224b42a4265e24230a3db2cf27ddbeae5cf66c6eb079bbcaa37a17c2308068045491b75cb94c4e503ec29ef5fdd8f81af225cba2b2e2337141271c2053cc0825245d8d4cdc1b2611c23cd694f735833db07448d115b2ec1561bd969ba5a3b2dda164b6c2a66ceb737560c675c6296085617b89872f5e61476fa3d3b8b6b5091245afb1cc286d286f27fc4c1413436938016d}
\pessHexLine{2efcd9a2c0fcee7ded74757b686036c5f6368926c28aab45a66be64e938e4d9bffbb1b46ff09309873cab2af52b9eaa7966081f1398e6c6c628d457d45244e44af9a3e439d7ee325ddfdf6a099a7209a7c596830384ed4092c145daceb2062893472af049a38300ad178286ec8a54952eba2dff73ee8cf7f0cd6f61d99146492c6582e93088f2246ec8518e79a820807f0aa3b65d6bb12076fba7abe964c9110}
\pessHexLine{383a40dde210263a8c99d28707eda6e50c7790c6accbc5de6927c7d50a2feeefffa8dbd9f080239be78e6bfc218d43a4d167b5bb81e76e9c9726a3548cba3321727f2dad53aa4ca3361db9656ad71434fe6412723c73ebec70df22cd889f0c0e11e359477298420c077c0a21b9f3f64a520f23ba44f16622dd7e7d8c5b7231cee065a3b4daf036b2f9256d6e23ce64ffe494cfb02486997abde5ae4cfd7eb356}
\pessHexLine{6cd735008e2dadb5a3a565854ed40ef8cd29b535f2e6ecdd3300ddd149188cd0a5c6ccb436f329d72d475006f6364f0d6f7670ee76d660ed770e0c60d3924a6132613f371d24b67d6ede64b1678c52706abd461c5884987171db176d3d411c255accac1361d221146bf4846450779f6cb6f1d8564103b81b4987725770629d8dfb4b5d2d43399d2e6bb8a7174be723a017d6c09d6ab339d7ee72040757b1eddf}
\pessHexLine{179611b1d5d3a931019b3ef51da1f48cee759fbce74d90507cf37fd9fd0f504b030414000000080000002100128d246e8c0a0000082000002a000000416e616c797369732f46696e6974654162656c69616e4d6561737572656453616d706c65722e6c65616eb5594b6fdcd615decfaf385d8554a8916520452159012cdb750ac86e1c05a81b614a70c8cb212d3e467c69642380110489bb6a53a0ed2a48175d}
\pessHexLine{b4cbaeba6ff7cd7fd02fe9795c9297331c59465d03f20c2fef3daf7b1edf3913a7cbbca8e07ee62557655c4e7f1e6771a5eecf55127bd9d33a5545ec9fe675e1ab497cd3d627ca2beb42a52aabda8d9f3e3a3d9d3e5459a98ee36c32d9dbfd097c1e2908f9d8ae57c45594aa2af6a164fae06501f8795e0471e655ea322e152c230fff4f7bda25147536c933a89052e9a5782a5d267118ab00ca0a8f4d8547e2}
\pessHexLine{2d202edb93c12112871a25a9e455a1aabac8ca0951591479bd843840ea717525e75551e405cceb608127fcbc5145095e9280ef2d97c8094f64413985ddbd498632944b0fc56775c76c129c928caa98e44b9541e9e744e2385efc72a90aafca8b525e3cabbdacaad3fba28fef5571de2d7e5aa8a5570c964e49db27aac2fb69971ead7c55968f56caaf69a7901d48f4205721d28ed9928337ad8c599ef979baac}
\pessHexLine{2b6f9ea08595df537a907865898225934983b7c71b5e9d430a0770fdf51fbf04eb02bf21513887eb6ffe406b369c5dbf790db1034fd517aac8694b6ccffae356a08fa4fd11cb2382728c5ee19ed8e6d78ff9a62eecc924502104313a4449163938eaece405810a3a0b4cc5b31e763badbb1ffd74c73aff70dfdeb1aedffc8e589044bfb98b349745dca04921ced09132bcd0834eea9ed5857d7b6e6e26c7dd9e}
\pessHexLine{36fa5b8e8e4cb2bb737222b0e2d6684899ed7370fdf5f72811ec191a5ec0f56fff0afb7b9dfcbc8965995f4d001274d367f4d42b85ab91d76008e52512be03f76403b2c228982e8b3c70e99515d619c4e0c2d1c75add292f9359ec96466f89de7ecfd068ccf187bfcdaf884b5cc50d06d0f50f7f6f8f45f4debaa5b1d81ce53a077bbadf524b480e148b4dc1ba3cf5aa69a2dc3c74832660452dad1e3ebbac22}
\pessHexLine{be4bd1de6ef7069fdc3a8b1b53bd88bcd0bac336453b9966d75c7cafacc85cd374598065d8c925229814922bf292c64571e8230ec3ebaf5e13616b601cd4e72e1e282ee12ccf949bd689837f2e465c3ac375b5f2fcca4d516e62888c9035bd4f782b7e849561205b362cf34bda201fb801ed4476ab0a2f2b21ea7d8f62a64c6274ec578f51dfcfaf966ae74b38bb1f040f90bdc4d6e319580dbee4e402d6c3da}
\pessHexLine{4be031fcfbcf709ce709f9dbf00d3b0039d08fdf92ff3460fdf8ad5315b5b2375d9e59bb29a6909bf99fe14555f8eeedb2a0c10098a0257a35361ce14271ae8227b43c96e0a69cff9b2e724a2c567046549cfea4b3f5a4c39c1c2de3b4ac53f1337a9a6d2a1d67543a942bca4b55b9adf6ac9e55c3cdf771fdfa4f0d2669a46b6966ad356a1b76616dadb16d3cc011641cac771b5e6e6d22e18639e9006e4513}
\pessHexLine{adbeb6c624fbf404e4246a55c1ea501b5ccca84f710c94f5dcd1314a56c5478ca412cbdbdc91efcd4c470e4a36eba4cc2f39c918de25bcc5ff5daa31fdbd7220d11e570257a25f1185f6a64c7f124ab82f43968c57e04c6ce6667981325e6c185d8ed80eacefa375879fb0c2666a81be6d581f6b22d7b4cbbc38d7777d0c2fa4b0b21935f5ede86cdae3a00b08c0033caf0b655e5758cf7fa5e245540de85a2b}
\pessHexLine{fcd616555efc1e79a1be581bbf83ab4135ffe2491e0c0ba1037108db30e034507e1eb03057e81e2b8a888c3d4147ecd68388ef3e530bbc79c25c74da3ac18729a2c6cfbc6ca1a84e5abd997a5d6d5009dec31d1b3e643e28dceae80ef3857df45a613b76521fdc8c5eda4c2e83a97a781f3711e342dd793ef96bb7cde9bdb4cbf65bdd533bb0bab8ddadcb41f3ead7b5a9f2ca4b5aef7bf5dc48426dce798e19}
\pessHexLine{f765976d9edb8c1b481fa6fd527cc388d1d693a902b80221309961ae5c4dc9d34f2fda1d186c93cea8ec87fa0d22da46dde89322c0c0853b25d1ad5a3b4b094688a109e3d2bffea957372416ffc82a043457e0624a421b56bc8867e45606c67287eff0968a30110e2347295bc941410ba61719f7334672d34845ea25f14b8ca3a1ff517cae9ced6639325c90136e9ea121ceccfd66b225bbe964db2659e36d8b}
\pessHexLine{4e24736f0ddc5e589dcc4aa99b247a2778db0e4e4fbc4bb0ba7bbe8c54a19085e82df7ca49e805aafaa6bdc182138085dd615d78c92f2a251dd1036f09c7f6766bd808a547cf740cdb8b66be84df5acfde7476f2f517e2eb239e3ce06a75c8b10f838e239234caa314222ab8e3da4972a6e4f2178c083e87ed6c9827c198668706e264f274a1d7dffcde8c04d4d219b9e3f696371cd089b2117c837d34b5cdd4}
\pessHexLine{5999311cf631ccc583d18a066c885f3fda430c2b687bc7c46ba1514ec7533ce60226a2fd1f737ca86bcbf65890ec3e68952895c10807fd1a715a570dbba6cb3a678909779bc881370f733e402046c457b3c3b5ee4077069b6dc1a18932d63dc7facf3f0e8ed860e71df429b113c7c4203ddd8d45d84594847178c1b2468acbb86e3f31f64278d9925c90030eee8735db3ddf61938ceb87d527095c5a791715b4}
\pessHexLine{552ca3bdc15e4df6ba055fe262501bdbf8c3286a9b1bb1807ed27747a5ead760bd0dbcd852ccde071a79d9f9437989b17aa0d193f64eeb3608c9161716d9af3a2023128e7abbc1e3360c8e56e31cd662a3ebdbd7abb0f57fe3dd6b297abe3bdd816c6f5510009d52957ce2dee1c79ceebabce752a28c665dcedc9a20277d4e2d236c41dedf956369098b1c336b9838e44f7dac18c260c0e0c7a405312b4628a2}
\pessHexLine{5744b91795d3f04464d5df340a40d95c6ad21d33658a6ec209c91322588b4751fefde29dbddd5db85ff13057621e4db54c6a1ddabcde8e702126344166943168a13c3f428571cf24f5b2baf48b78590176e3736f1ea3940807430c5b19d6c6d982e7cb3cc4ed66cc7abeacca2a4ef15126ba6d6df3f3a2c016cd5dd48a52440762ace8580fd48ee921e8a795b446c34aa973d113c9413c28f0bd2230f00e37e0}
\pessHexLine{32aae3e9a695e4b8b9559e6c463b983ecd078ff9f1ee8eb1a12ba7320adcdbbfa3897e070dfbe15d7ef651f94a28363a5c5a58a6efc69e6ad0d58c55ca137ada069e684328431a235750b1671ca5fc38c062b3294897303fc1edfb7b3fe30ddbe0de89b30611c46b0d50b02752ea002747f7e02c34c7392733a84b72011ae12cb0200eef5648e1b5e295e14544ddec3492e1a91e0dded36cdaf277e28c1866b6}
\pessHexLine{06bea430546a09568f8f22fa3aa6abbd5e8077ac1b95dfdda79d3d2efa9f90915c68bd8128de3a67e8cef2580d4b263a99fca4231e76c320ee855175eaaeb1de983a0dda6a4ebde6bc066d2e696534f5181c9a6d1c1adbde0071b0c167ad7fa77fb7eee1d12abc6ef674d4336b4bc9196d2e9d2d59e647dc0a19f4658818f2613459d4b468680b96a299b016d61a1b47d634c023382ac3296a4b5a87478bf493}
\pessHexLine{e4db4d21986657d07b6733c7efeceb582b207a6173d4051278b6a1763bd7f3e66451dafc487e0ae890e35665c9a8a3ea481295e0ead5ea5b985eda5024f1238eca2d1d4aef39bbc852c624376cacb57a2d42ee728334821bd51dcf1d1cad67074a24938d7e4ec6a7e996f1e90c3caaabe9701430803659d98d03a850c90d39594984d505d9d820c25263f52d442a8d7757e34567f596a2b3da808137d48177cf}
\pessHexLine{6df69e591a46209d336c894d1434b4d0a20019fa0c4117206d57232f34c588fe2dc84460e9848eb60356247d8d9d218da668ed4724ac27f2b39124b1f8038e8cb14dc8e59389e162139505f4778bdfa6ff0b504b03041400000008000000210094ca64b22c0a0000871e000026000000416e616c797369732f46696e6974654162656c69616e4d6561737572656d656e742e6c65616eb559dd6edcc615bee753}
\pessHexLine{9c5c9554a87514a0377255c04e6d0968953ab6af226c88d9e5ec722c72b8e20c57da7503046e113b57fd017a59a417bd681fc0c87d1ec07e877d929e33c32187fb272b69055bbbe4fc9c73bef3f7cd4814b3b2d2f040b27ca1841a3c165268fe60c473c1e467259f4cc45870a95520eccc278f9e3d1b7c5133a9ebe249c6147f58d632554170eff02378ca590a0c665599d6637d38adca7a068fcbba12bc829c}
\pessHexLine{e1ae305ac08c961d72a545c1b49053e06c9cc1b82cab5448a679a02b26558e63a51cc0f38c7b63302b953e2c385375c50b540c94a6d74241c5351392a730e2fa9a7319547c2a94e695a24d7002fe9bb35ca430292bc0a54c4e739c3ea9f855cde57861b7c2d987f702c90aae666cccadc13d58ce3be941a0b84eca19a90a05bb39e3acd223ceb482a35f7e423f4139e312d4183f527828a6bf9ff18ae9b25276}
\pessHexLine{a041f24131cb05426d6c86dd4e306b7ac3cf182e45749b8d1ab07d156529c76531ab351be51c141f930cbbd36739530aa5e64130679530135e5ec231acfef4f7af21bcc26f280c2e61f5eddfe85d0417ab37df8088e173fe25af4a9a22a26110a47c02ec06010e855b1341a8ed4e117efca6663984a72620aef0c5490030ce58c5c6e820b882f0891828410e0161177e795ea676ff280a029df112ed31421236}
\pessHexLine{9be58b1da2c2397eebe4a018b09ae14ea0610e2766e781d2e98334fd0c558030d4c79eb48339fe460d31547175ce35f06e4b7abf4f556b969c7208576ffe0c2f9c8af1a6548ea307a8d08b2842a5125c595dc305cec6901a500a25fc2a71828638fce30fa0300be182374f426af4c10b4820bbef86e2563b5a5e4e12c921f35677509a7c4cbc5c8350f9d8ed70a541d4779d828f7d844ffa7ea5d1bdbe6d91e6}
\pessHexLine{371a6ef0d31a423bc6dd56314bd3a4a8f3b8816f50b05942efd0487aedc386cf498a995f891186e6ac1273aa10ce6c21e7581278a2ea225138155e3e8753d4e9f962c60fbe360ed0f8159e0fe1828495456121391d7683a743034338a6854d76bc429896edb309f8536fc8c4a5c3af5102c2492de1fd6b38f935acdefc15345a8c101ec0127fbf7f1d9970ed0db40b71060d3bf00c68a5c4b4b868a6c4d06042}
\pessHexLine{70a0b1c37e8091f958168ad87b4ec59c66d9f4eacd93d30aaa491e401373ba8dd7d5b77f010bf83cc162528ee34db176fdd1876d8d6898bd3160f6382f13130d2f7dbfddea2be5cad069e3a83bbb6809e1fbd71fabc8fa05bb89e790a5e78c5a4eca3c75433f0f2832c120854d4acc217c441f038cfca7629a61f78b3ce0fa7160678e4b9eb8d96df250e2180931a5112a40c23336e7704646208ed8536e8c66}
\pessHexLine{a8d20bc26e1eb929994498dc145956c5b32b3be1e4c82260cced4fa034a56f89ba8a957967e50fef83799075d1c094c9d82d2d27c827f2a4947c084cc31955636cf0aca2c01d111da0a2751862dbae9e62b83c922939929c84da982c72fe3ac0d55e8b3b772deea2e963e743223087f04023783edf88c115484e96611c02d2160e8e5b0043a1d659029bbe73b9e33c6631d28dc2f298b2d6d8878988d046b524}
\pessHexLine{db91912c911a581a43cc0427a17d1c16868850676de80e2ad7abc90b5749cffd80ee9a6c17d808c8fa68642078653b71431e1edd8cb9528f6ef8b836dcabb1e68bc7cf6d065126b4e5fbbccd885efd1f20c58ae01e84e4bb81ba42ca68d17e8522175df749059b969234fa69266d69f36dc67678914a0b58da84f553f5c0b2d0dff24a22290d4dcb5fb409ec52013676c26dd64a76ab716c944098363afd61a8}
\pessHexLine{0f1651742f3c3fb638b8d05c87cdc9071242fdd0e4742fab5b8de25b9d161b45d2896e721da8ddb986099b75ff96f2dcaffdae185055dde2ebaf3e3d396faa01bfc10e9e14d898c74c6968e626667af839d3037a8dd5414a3e45bf5b7ec1f231d29a2d5cadc1722784fdc83bb6bab8ba443d05dc0f6d9f78152b53588d9a29f47c16af5385d88b197ab9a582dfa977f6ba59dc51db61dbff28fbab5a3e752719}
\pessHexLine{9b211d2777b9720cbfc3091036794443e1aed4d9378882ff0017c398021db3db3c8ae363a262e64d3f1f50194c9bb0a7e082aadbd263ec389a74c9be5dfd50a83513f6a7bf2d47fd12d0a57f4f9f2ba71195805e99b0650045139734592dc8c4cdba60cc8c0cb76c3354483ae152ffc1cdaf85ce0c5452e4b48565b0be1a43338cb1802d8256888ce6510cf8b36287532cb298d0302c9756d927c36ee9d105aa}
\pessHexLine{e959d4581abfa4ae79286015c79378216e34be8772e20ee58abe53f7c1a424708db9813b8ca33d97c674743859451bd009fd9a137f5078562e0bb3da1eed1d945bda1db62e17014e895dcedf57e76d652f90306df16b68509908f9d49cb830f097514398e7f10645f1fc8ee5a3a9037448139b73770541eb7fc7e85c0adf41c361c71069559fb4f9d9b2ae96addb24d5ec5a4e1e4b53cdd92c862e3ee8750c14}
\pessHexLine{38f4d89ccd533e2e530c8f9de5c33bdeb699b079cb33b0fbe0d1edf8e4aa45a5cb758fcf7c80574372d43685e2bb389c3c6ea62fb71d869ad8db71f819369313e7cecd826ebbdc46b1d9a3fb1d438af43ff23abfa78ae1fec6a9a88ca55f1b8772e742f4d7ed1275140d3b4271e1b7b3ce753d50b298b0200a6e4ee85834fa21bff4189d8db1242fafb11484efde1a2af00fd4337bf7f617f8806f56dffd0b8e}
\pessHexLine{f0cda84ea7dcdc29d8eb24ba0b38a6c9d8abef2189a079efde3675fe92f39917a284f5c3b2cc3fa872844787e1a5d9f900f7c37a5fb0ea92a7e7a4bbd9b72b0b11496dcbc22eef8a49b3cea514c665442551dea94a6185e5f0499f7056e5f5565e0be01b61b0d9ab9fa719c6d6dc28f713cbdd9a9a9698058e3f9126083002fbd5a537a72387f4126327692e6f929c2733325265f4fbf0536393d90637211e86}
\pessHexLine{e73b3ca4e92c82cb762b8a450617aa1e51b5a3ad90280ea1a62b25c87aca34e6113a75c7cb09930fa865b5014bf870d1cfed58d55b7072996c2d75189d180d13d1dd0ada21329dcc1cb66b7b3cd29400c20e3f57afbeb1952021028b5c0361b1dc7950cc2aa0548bda5d2ce1140d61a71f9bc221adca89d8d2c744b70989d61c4503d3c621dc82d9b8ac2a8e6cde9284a6ebcd9b8bcf3552ddc361bd9aedb074}
\pessHexLine{f3ccd199b1f0cc182de8308134870e696bf1de4efaf187260ce7bdb279bc2f180ca3b571804618551e23d86720bc90b0d5f32ccee6435f5839a23f40c0eafb7f8b3813abefff63eadb1f29226f93b8faee9f4ea6079cb3b444fbd94774c96bdd77662280ce8759e44d36470a6dee7d2b73397416afdd262fcd9dbd6b72bc486a296cbaf7d66522ea3501af891a40d53512e69d5422dc5322ff9fd4cce6604700}
\pessHexLine{83edf9db97b54fdb9fa9875f342954b748f9d57d7b58f0c1267077ddd576cdeb438e9e26c18bf6dc39efddd96eae6f732aa31e64b4a55b135dd5dcfef9c08b2f5334b2796c6f088b82ead8257558ff1ea1a9f886404c9a2265572610ae51dbe6f89f44defa901ae2bc2947dbef275a13d78b4467cc8e02d1fe31256bd3b86f62930a78d452b35ce8a04d739b837e6635cafb6579af79de366880ad745b855b80}
\pessHexLine{296bd771752277c969b39c50ea4bef03d519f73f316dddb080cb94fedff267d4ff02504b03041400000008000000210060b912e6880a00001f25000027000000416e616c797369732f46696e6974654162656c69616e4e6174697665416e676c65732e6c65616ed51adb6edcc6f57dbf62fa465a346dd9f1431c2b8524db4900d57224232e2ac88b59727677bc24879a19ee7a9d0628d022709f0a0428fa9897}
\pessHexLine{006dbfa0efed9fe84b7aceccf0b64b72653b0d500112773967cefd3667c4d35c484d0e339aac1557e1539e71cd0e272ce1343b113466f2258ff57cc48700cf68b660f1b92864c44ac8e74fcecfc36754f325b3789ebc6151a1b9c846a33bb77f450e4924d29c272c26349b258c084923784c85247a0e4f43e0762e455c449a289ae609932139cd1899f08ccaf5682ad955c1b2684d243040b8225c2b22b2644d}
\pessHexLine{7896173a244742cf8928347c212b216345a864805e28460a05a4276b243692a2c862f8aa8c0880c2b0801c709af0b7b062284836e34a2317b7ef8c329a3295530037a2b61462e53e44b9d448e42c232a82474c8ef8ec3467926a21ddc2195d3d976226698a1f9f1529933c6a7c6c2cbe04094ec40ade6633e296cfe994bd90c8c5d705cd74911aa24fb248c4006549b4587bcc675c97485b2bc7824da73ce22c}
\pessHexLine{032d763882db647196d4921939fcea0b2bef2813191ab5d0740296542c32e6564c8f458e1f494adf7cc9a8d4134681c6fe83bbf8b30170c6a2c72c07bbdd87e5d168492537e8be5d90943c24d77ffaeb77c4bb824fc0225990ebef7fc0773eb9b87ef707c28367ec774c0a84e0fe25f1620798d6801e45340618570084fb66f50b70839c5cf9a311585f48961250855c8f97342918f1727264e9038ad70eade7}
\pessHexLine{f4f09cc6e03f958b87d6911ef394650ae5f27ae32504a33209547d9f3c1c11f8f10cd56f0cd12b02e14190f2eb10d8f043cbcb01e9c7677637367aaf032d0b06d80fc0dd81c2643d8ea8628acc410883f6d1f5bbbf80364065b0fcef7f1105316ce3e8a2e6253801df0f311ec762fa340b6a176d384e18253cb70a0b9e532e2dbf6315d18405463a42cee10b2d572291290d2a0c760834b02e198d4bdc3bd41c}
\pessHexLine{cc8318d6c7ec6a9cb0a90ef0332aa78dbd0c2d879eae2e0d76b92217f0c5b943a960effac77f182506f3eb1fff59ba45a550dfb79b8d4a2fcea80ed305fc450e62bebc6ce87b40d5f35f483b0d8bbd8520baac032113321d4f304bda38785d468275d9d211c0f839a49d10c1cfaf0a4cb63dde5c7af2f59f7f229fdcf9b472ce229b8a2426f52678a7f2846bab29b4c12ec7b30a7788363943306b1087d4a0a5}
\pessHexLine{4a15a9c940e51b237056a4e4a25f360801dc42936381c5e94d68955631baa54ec4fd118847319b92a42ecad6146795290e485ff90e5706bed6ff19d9036e4ce1b5a8f28d14d5dc6ca2373ec2e25a61f0c95e67c571947258de1f8db8096e284ee66d999adb5c93f27553b206a74630083228d5cea60dc0cf8848d98c42e459ed4c0a9e603a6d25eb09d398f28f844890de11c2907d13a80f0f400d0983fe02a9}
\pessHexLine{6ca5cebb2e9ef77d07a6112ca53a9a138375c581d9df13cc21e4e0732cd2461bae54860873e67a8b9c28084655241a364c69a23a77d0249f776cc12808690e95170250579f6077ab3687623a856a5a96f79c68b7dff7ad7eb0091a508e57c775cbbac75c4605d7e14bb37dc8eebe55e9868ae04dad247c6b10e53b9283d95569ca68e666fbaab4e5dc01aa8c94d08d906fcfaa0e62580768f4b3aa20975e5593}
\pessHexLine{c21d7e08a24302069a1d9670cd2330d5bfdfb9c3814bcf9e67ccd3866a147ec3ef4f75217f0fbf5d22583f8f0035a74b46e635ba4a679d6801a1e18bc869526dc6706a568a8de605e06cdf8162d92c5985d4cdc3a024b66b57c57f23ee3cd530d9d2276310b88152742aa915520dacbac2aa9b8ed026e1579dc3bcd130d983419b5d5bba08d5c0478327d6c913c3a8834d3cd36c068e0511d181fa308716e20d}
\pessHexLine{2c8ec107bd784d631e8d4dceb70652b80466f3c37dbf6a52a86bfc9ccf06e8928149992eeb041513c0f2d8bdab823350810e969770bac243ca5c841a4e4ed06ab21d06efce943becddd8f47f60ee26b73fafb511f3cd8d7def638d5d26f07e5b8fa8d6924f0acdc84522a07d201cf40807790e27b94b7206f0a748b83abd6ea76c054b1f98afeb33717f4f3198d387d3f9ff24fd22d40aa17a38762093c12eaf}
\pessHexLine{ab516ba7f6dead36e71ba537bbc4555fd2874f5c9d68571fabd66cd5d19cf9150bd1c75497c90df8efab3b37ad4f160eecd06e8d27e698b2b296af459d7408db51e41aa7e932ce5a21864a77a1658f08ec0d05cd40cb3b5741ab4618f3203b43292e425581acf355205d9cd98de3865b5721e2f2ddb80425610858b09ffe78de9b09ef1765bd6c75179836ead3d127b7167b1b132f3b816c9e23edb6c5c38385}
\pessHexLine{0fee91efddbb95bfbab7771f1e7bfb388fdaca539ae56ae8bc718316d2e2303ed6a6deca35b189e04824890d1ccf4c09a61c4ff2334660473384bc699181dea071be5b07e0560875692077b5cf7255326cfbf0b85199e38673c4ca16b396fb93479f7ddee5411d238b76628c6a6e02384232a91f1fb7fdce28b504378c96c5c9e9c7726f072909cb667a3e2e35156c0d57c31c4eea389662c76e1ce5b61b3200}
\pessHexLine{de504fb9058fe42f98d241f7b262c8054e007a00701031845f145af198f5ec06ade022f25db21c0cb732c160b3dc16b7b7c9b2602dbd63cfb0b834a6b609d08c87b13d389470f24b99aed46ce3d28ee3d5c618a02b689a03d69ec3e6f5f73fd4b3adfe28039ae43f7fb330036306408551f31aa3c6db716a0b4a164370787df2a459053b6a20340ed0154d26922d6179c5a01b1ad60032e366fe76ba1e56db3e}
\pessHexLine{aca9a9c88329f2f96ee2d5f58c57126e36061d78f3f95a710822d37f0ca2c79796c83eb9d5d7f1903d721f563dcbee366dca6761cca244858abf653bc651a38dbb0974c4c80e35ded70c9979ec6a204b2fdfe21b6fbf6e9317d0ea3b44251b39f815934b666fb1cc05167421b12d09137c87df7e7b7aa6cce594bbd5b27767703210669ba672c6b4b99f2a0b95c33f960c122060bf414f6d4b56dd57dbef9065}
\pessHexLine{a09fb720ac2a1d323c37efbd96f9b7c47638e63873c3cb175e4eca073cc00fb668e1349b7846392f394e974d756ccc7b9b5c54b1c77d62992f272d54293ecb5248a8b64e728cf87378c562b4b43b710d455a7f338f337ff875f246c87e87d28ef1db5329d2610d9493a1f78804276b9944afdffd914e35f8e9071aaebc3bf04a3feda09fe7c9fa19f4d5eeaef4d4dce4fe063498842ccdf5fa2b38b84af06f4d}
\pessHexLine{ab11bb4159eff9068aa590e102da1c0f523eb8fb095d838b437285c045eee05c1b4ea8e2eac955c197a15aa7a913d4afcc4ac8c76234aa82b2f2eeefa5d8e8ab01e1e638f2e867cc5775e522dd5ece2d33e4a06fd999b9cdeb62e362b2bb6e06156933903149037b430f92c4a94d2c437254bb8166bbd2bb1c0968d4ceba411a3f5e3bc7dae4660bc907e659708b851f5ad18615edc477da6eca36046e13caab}
\pessHexLine{576d31de2b87dc6cdceb8740ee444d1e938559aa071062a229981a0e5be3c0b21fc0190a7ef129cc6de44167f1aa6ac170c36024ea55f0e090a475e8d91c2b5839cb9c8c25c1a649d86419439136e4f9b53b9342a593822c46edf995f1d5a06cac82b2c70c4c7f86932bdba3055b17029b4cd5c32ca031daaaa16c0925a3790f3ad8bf0ea44c83e858284c47e00370f4737eb47fef569fc7ecedef3d78f0e9c0}
\pessHexLine{b2ffeadead8d03a45fb9271c6407efeb4aa76a4d5bb73da7a5810f6d815a23a96778275e24e3848ded630ac967a7a07ec3bb5ae7d4a38a86eb089c11e04596e0ff0de175d4084e8af8bbeb5f77fe0b504b0304140000000800000021001aae453491040000ac0b00002c000000416e616c797369732f46696e6974654162656c69616e4e61746976654d6561737572656d656e742e6c65616ea556cd8e1b4510}
\pessHexLine{becf5314b771d6761290903032d2ca61c3818464bda7ac36a39e99b25dc94cb7dd3f8e6d404208413882c41bf00edc7901de619f84ea6e8fd7f6aeb3161c2cf754d7cf57bf5d544f95b6702a45b53464ba6724c9e2698e1509f90c85711a6b9436a1c8f8e2cbe1b0fbd209695dfd5c589ae321a6783b14f5b4423d50c626c9c3ce4710c950abd2554277445992252541c8127292422f3b2fcf2e80a4b1da15fe}
\pessHexLine{ca80282c308b9298144ae992d92cc23bb213c039ea25283b410d258dc982607e30532cacb04a77a1f33091a24633150546643b3ede76424d51c2dac553464f232a44c0b8269e29a709f5964c73339cd0c80e48178e36b4030676400c148ed80af1add9bd59c72f914a16aa9e3a2bf20ac160884cd434a884310cb14ae64253b8fff62df4e0faa73fbe8774c627d6086fe1fae7df3dad0597d7ef7f006a3fc757}
\pessHexLine{a895e7a0d65592943802619f8418a679946f414a8d3c9f977c7ef54c95907efc3a6f3161c584a1f5c9489f6ae5a630f354c3d4e633e8f9117afd04a0420b7348171b2dde3273f46105e99993c1a7ae9b965ea10182458ba5d661fc4a94a216baec6a279b08a7b8c0c279a90d65d6eb7bad907be81c4712d505d50839cc03326a2f5b49c2e5a238198dbf59a1b4e690fe17bf9f38516d797fcb7df60036719d31}
\pessHexLine{0e8225a42327d9c3fe17def3622234573817f00c0c2b603a1c6ac36e1dcfa75e97d7744bde87335fb2552747aa2a1bd34cd0efe0723f6099c6114934ede944186c88910bcdd58d9a70ff8db35c816039a0d1fbfb61b28642c9b186c77c62af71c1f26b3007a52bc1b4cc6a214d153acf0399081e1b18caf98e52f1a98513486d77cef9d829b016f4431280194fe005750dc9313709ddc9bd89df06ee9bf0912f}
\pessHexLine{b382436060c2fc6ffa14887fff05c6e586793e07c3c36f43e433fbb78b3353a34c224cda1b0819ce1aa2f7304829592d394fb375476a1c93e1dc9aedda5ceef4f47665f6e06b66e76e8a95ebaff7faf32e1adbfe0e2eafdaab5091e18b7a3d3291b05bbc6c9cdb2bbdc19573159281d5565b6d2eef6aacc3e053327b0edcd36ab1b96ea0cc1a301fecafa61a363c07eb9047cdf996f2e8e7c1862359c607cbb3}
\pessHexLine{8d51a21615ad38d12ce3dfaa1057499537a94755f82cfcf3465e80264c0fc8b6ca60e35afb288c57311edc5a3489675cf8b7735dc8e9feb8dbce687647feb29a5f962373777f9ea2b2fd6ca53edf5d1e42e7428e318cdb0f24afc95ed4757ce26e5b59dd24ce07ec56c9faf8c5e8a5611cb19e56d7b83af3cf70c4f8cf2f1ee440f9177ad1954ad7c3d9ff04c53a5b2dbf2875e062820661cc11e5854623978a}
\pessHexLine{93164bbf08719ec0f04ed36c51713a77d0f0648e9b4a112779e20cfa2700501413d8da9dd4282861479d36611fdb02ea57263f7b78b7f2fbc856fe47647d8bc6fd81c7e5f5af7ffaf4c7e7fdfafd6f4c85e7ae464dc57a713947c3db5281a61b303e65e303ef489cb65c0151276d555f349be5cc561e653c567a04eb8b2a30f22d97e903483f7df4e8b307697ef2b8f5fa939b9cfb26133c6783d415383f907d}
\pessHexLine{691bb421cb3c9cf98f9f955e7f4d7592e6ad602a249f20f3d93fcedbc6993d9fd96994a5ff1db598fe0b504b03041400000008000000210055c3f97ece0800001d1a000028000000416e616c797369732f46696e6974654162656c69616e4e756d65726963536f757263652e6c65616ecd59dd6edcc615bedfa798de910ab5926db545ed2880a5ca75813876aaf426c6961891b3bb23931cee0cb95a6d51204d}
\pessHexLine{8326b92a50a02d5020c84d2fda27288adea50f9077d827e93767f8bbe24ab2d18b220ecce5cc9c393fdff9ce39b44c73a50bf634e3c9b59166fc4c66b2104f2f44227976aac4742a2329b2c28ca4dbf9eaecfc7cfc71c9b3a24c3f2a53a16574ced33c117a343ad8ff01fb642ed89484ece75a44d24895b148658556492262a655c10bbc336caa342bb03bd72a2ea3627fa6559933e3848d475690cc0a31139a}
\pessHexLine{cd4a614c2dc554a76ae1bc606229f4358b7892b042d5cb39d774d3886731938581346c3322c0439494b1cc66b4d51eb38b46c682d9db256ca69363b67f30ca782a4cce23e14cef39a876802a7524462a17193311fe8ad9899cbdcc051450dab885ca674fbb17d42f5fb5dad6afcee126f1421410df1ccde1aa954cb170b6125149c691ec9d51ebafd481ca5416a9342f0b7e91086644d44a3a4db831d02e192d}
\pessHexLine{b996b4feeb372c658fd9e68b3ffd86790b3c41267bc336bfffa37de7b3d79baf3e6332601f894f8556768bf427ed712fae8ea4ed118f5b81ee985dc21ee9d3f2cf08040b7f348ac594697ec5bc9c9db8eb71cee0a9de82c75f90cb7872aaac61ab31e27101b83c3e1eb11b6b0646419b0707ded19e77f278f3c55f7d1f1277ba6e1cb53fd882c58c33a0b3520cef00b89e6adf7f89c79f963c615eade15d2a56}
\pessHexLine{f0394d649e038de3080fccb346d7f79d30cf4b389433103736d769cabeffd28712b9964be0c0025869913a8542c3a7e23e5ae1ee9bb7674aa7e78b926b8870f6b55ae052b6f9fa6fece8e027509d5d5c4342994d551257ae1832057b0cc05ee0efeffec980ab32cd0969f4db5e176665ca5eef5624d8f6de1a089b8c467dab85d6a0929ed9f31c8f8f48e5dcfeb42b87ec7d76627fc42df8ec3b8b3d7288377f}
\pessHexLine{e1a05a5ce7621c711db74e23519baffe600f1158bd4461b329759e9486fc64779cdceef2cd677fdeb668c9937287c3f71d1b15652cdc0df63544d04d00f24380f81bff57791391395f0a76667f76b05bb9a7163d8427368febd389b4de89e660a3a810f6d8e0816366ad3c669d359ee70910881d213d620784ea2bf61a322796a5cff03b11055bdb9343c4d44b39ab2e2e396075be7eeefbb596738818720ef4}
\pessHexLine{5abbd4423423a551238ab0d9576d03181068840f868c0bcd518abc8b6bd2b4a7d4d92a42d5010eb2482409856df284e969d2aa212c9276c6f41e898c18af6f8b68936556d69a5e583d072f0c89e126b4292fcd3c8cb8299a2366aeaebaecf7b965bf3d164283b0ef64e6fc473edc61d9db91e60ecb9b5bee09057f4b4d1b33d0c5a43191182596cb801ed232096ab51dd7f0e2141e09c81370ba774482f0744c}
\pessHexLine{8fdf90c89a969c5887640f42c3040e16c914de0a6bd89cd11e709958215baaa32acbc48c85bda5305531850315ccdefec091e9de89bd51a562c61b4c5da812ed0ae25f157d87c2a6de13b1868e21091048d56c2658d752ac7803c9e138ecc1c191cd45baa6cacff93ad83a1f8a05dd119ac5647b3731553048f8a1cc60acb499915796c2bb0dc0816ff270826d5a1673f08e08e66beb69e7c0b9680b1bfab1c2}
\pessHexLine{661ea3b6f0a58e6dd16c7a8c6192f6addf36dffebdbb1a6622b45563f3ed3f5ae1ae845b0b5ccff5987dfa42c5bbc56ebefedd16a33b96a9f78b4529972fa7a73876b668d8c4ca2451c1d3383e05a53a85c462e2db5e791f5d776578994974c369b76b65f85334bd748791b5984983076a4ead21f5e11633cf79cc535c35d64266b158d9f2d21a0be5ab7d1f3ffb645c35c5cfd0c24aa17f89cbb8be26b9f03f}
\pessHexLine{fa7d48ed1d66876df9ad6e26ffc287b522f0c01b61a14e02160da34ccb0cd973fc016845f0646c1658dd1d4946c9f9db7f7ff7af860d2140ac8ab6b0541706bbec768568d2d035847a56899555a2a7e29687d8ca2a4d5b0e3b5c5cddbf7ac20ca62170aa3d1d6057b0e56078f5525026001aa19c4e2775aa4dda94dd91e05540101be7c643df3a8d08c5dd7ae7b98080174f0b673f2908360c81a3c9cdce9172}
\pessHexLine{1b138b77672b7b7f8e71d9e1dd83c2c26e09aeb9b76ab2318f59151abd5a80bb81eb54eaa894c5d8650dca520340ffa67278555bbaa8deb85baad371af81b4adcd36a830b6151f8a69d1bdc71fdb41aa636b458b1f2a0ec21a972e9d6c0ddc6af06c0f5f4780ec7449d4319610e75c5029dc4fab60ca132308a786dc516daae16ae146c783db9c164eb54ac3daa090fef37a79bdf0276deaad2c7cb981536d32}
\pessHexLine{adc60fd9fb4f3ea8b381e407f3e069ed7aeb055b1b6024078d65b3c016526404a1315b763af90ef3fd7ff5f34e92ed37692267de561df8cf5fd8895249b7c55f22f5c9801a596d13b846bbd58fe9daafcbe3a31fef755bc0bd8e282aa1bd2e5fbdd999a6d87bcbdcf008f5bf653492f5fc9eed86f74e3dbbf3e03bb629cf9be6eef606c5ed6b3a8bd18065839919de1c94f241eed84e5f04c021a333787756bd}
\pessHexLine{ee64da861f30b6d347ec06900a5bf7e119c084529a53d123cdadf995ed358f551fc48618b3ffa96edc6e3e61efb1474e42f5edcbd582cb46c61dc0775c2f0831e206e8bdce4d3e79a64f5f6c9af059e5f1faabd8a9c2ac76e90fd35d4b198dba61ca8dd9d2d9bd6a2daad3edd2f2e5831e49369b821b5a849559c652a09b057499d17de47f9ec8b5a81be3aa771ad32acc36422f211446d081c990e615d57554}
\pessHexLine{f7e6f6f1123cb6232331c6949a273f2faa76e394e70d4dddc98b6fc5894ee6aeef1c8eee1ef6786ac8e1603cf80c71ec14a92aec977e6734f8e18f9aa8d88f04340377c0d334719d4ae00eb0d8d59f3c68b6634ea7a9aac703bde83645e60647c3473d861e86acf34d9fb27d6a627265243a3f595cfbb5f8ee8d3bc9805df6f13880c26dcd82b6736858b022daff414cc25ae4e05cba8b509c99e14519cf10c5}
\pessHexLine{266c129304065eef927cf55e3d00bf0dc6ab680f0dd4148da3bdcb7793db9dc11d9654864cef01aaf6850d50aeae421ec7cdbbe64ba63ba63071daaf106870426cc5a8cc0bb44071198957ea6ad2f3ea3cb356d9762811d415a969f50521d472362facdfdc207d08c35aacddcdea7d248ebac5712430cce3ff3bff41e3bf504b030414000000080000002100a33b9ddded0200004107000025000000416e616c}
\pessHexLine{797369732f46696e6974654162656c69616e506f6c796e6f6d69616c2e6c65616ead55cd6ed34010befb29862a4876b271e935524169041207a0a2c7aa096b7b6caf64ef5abbebb4112021812ab82124cebd708027e0cea3e44998cd8fe3b46911524f1bcfce7c33f3cdec1751564a5b78c16d5e88281c1619469a87af74823a7c2d6416bee4d6f3f6fb0f6008952a665295821710a95a26a024486e6bcd8bfe}
\pessHexLine{94173526a0d1a85ac708313958034282cd918eaab650a0cc6c1e427fdf93bc445371723c7e7a72123e1352581c4658082e8f9b349e97600a472e1761fb290c60fee93bcc2fbfb93380c121cc3f7f841124cb1b469f1f40324841cebffc18757dd93b08c689e751114a6349654963b9b4e0c7cb10026925a8254ce0f031c44becab9f317bc4a219185156f3ab5f0dcc946bc1a302274b1eae41480721d71007ec}
\pessHexLine{a00dd160f02481b72964db4dbd079fb7f0d200fca8f59d053b9351bfbd6c95329a79002ab29cb8a7f44356b3bca6ccee8e6f5d1db129cba7abab88ae34a642e222aa77c4eade9435199e4c5cf1e4720ea7b41221553f29ebe28c4cbcaa8a19ac8d440a1d64fef31bf082c744755e5369a1d55c1af09d1f053abfe5915ae27c61aed4b933bb438b2ca748e24d9598f1a0f53308b6c1a7f70cde0c8810ac70addd}
\pessHexLine{e394baf73ba5ee2d5372cbc6e97952f1a7ae639a085b73c38d5131db3095da49accab2b1b88f33a80d3d7ed8e67335c915e71ba228036ac7d2bf38c25bdedca2767ade3218e32e76462c61798b9c0d03a331b2a48b7733b0ee82ea64f3cbaf8e10b7baad1e5bcbb1d8193f777da213be3e8c1489a4c11bf267e05cd87ca16f86e48c16b222f9338254911b67169af4c6584895a67c3cf49e2728ad48056a034e}
\pessHexLine{01a1d24aa50654ba46e4a426b22e9124d500792b8b1bcda226634bf06621a166262dbf80bd45e444a50f610f2cea92c8758757f258ab89ae0b34c4c73b78e36f3cfdce451038bada46b2dd70ec5c400f3ab395af93aced80adcf59b013a0bb01689ed4ffa38ca18303a26685b4dcb96b301ddc111ab7a21a2a3bf10ecf7c20dc8056be9d9c561c691e77fe43fd05504b0304140000000800000021005f34dc36}
\pessHexLine{03070000e413000026000000416e616c797369732f46696e6974654162656c69616e52616469784e61746976652e6c65616ecd58dd6eecb611bed7534caf22f9e828b1d37311375bc07692f61ce4e7c43e6d83188ec095b8bbb4255226a9d53a41805c04457a1b20e80b04e823f43e7d133f496686d2fed85eff34bda80d7b2572383fdf7c332457d58db11e0eb4a8ae9c72d9474a2b2f0fc6b252421f8b522d}
\pessHexLine{5e5b33b5a27651f4f6f3dfc1476d55c184859e77c696605adfb4de8199809f49b0425f80d025946aaa3c08abfcac965e1519bcc169276a1955a693569650285bb40ad79612354a5e2f0aaf8c46751aa4f6424f2b14b472aa9c97d6b1661453160ae3bccbe0f9db91469dae118584d71f9e9cdc11c1a7c2abb98c4c2335b8023f4a3854d3cf1a698537d68589cf5ba17d5b1fd44da526aa10e4c67290dc380ade}
\pessHexLine{6e8cfdcdd88b60ba1f3daaa4d083e4b1e87af0e81165cb8f2972a5a7c1e476ac37a7fea2d5c4d87a73f0c8c809faa910251769a30b53631ec4b8429025831839e973d37020b558fc590aebc75220debb2fdea19f688ee9e115df5c808631a5621faebfffe95b882ff109edc1055cfffd471a4be0f4fa87ef40a59fca2fa53524a192b328c2dc41a7ac74108f71cd61abaa1238b60462d56b21d509ec8f502643}
\pessHexLine{d1b6f2a94a22311e5b39870683be6b71179c09eb7a00432ab381411d8cb3c29432e1ff83c281920fe8dc5419161d120641270a735863d483a3fba32e4942b8baadc7d292b2f3a53a2055e80ff98a4afe2a8bcc4c50350e9d279937683e8a90b9c6ca1a42aed0ff953fa73dacddd95d6ecf7b1c759f8d9f716cb01d01fec4334add8998c83796e838000373949cd1f2f09ec9b9a8600e431a46f1f93ea9c30858}
\pessHexLine{0f4571b0acd99ed43d361c61ccd91a43877a079cc3dba4d5a060f4473851532d4b92cea466273a8a4025c9a8478e811bc1f80a6d8aa6a9aee0d018ae1c044655d266ce0b2f73b9f028a1b44760143ed90e4e1ff2309d5853531a732b457986ab4aa7ea061b0a9a3925efd3deef741b01524efc596f7053ca99d616320fc290e3efcca5b33909af99b90541bae4c44bed732dfc91703e0d70b0a1491545a6c6a6}
\pessHexLine{71579521045163d51c318181431394dd8763b87c7fefab0e2e9778ca05b65088d1ddacf2b9535fcbdcc96a0239b2109bb3cbb1dc79b6311d3ee7f461d574866bc657d8890b85e5143885efad9e988a78bdd17b3ea0dedef7aa0c954e25c1f60730b59c8aa14a4459228aeea526a098adc4e0183d26b6f1cb2ed3394043b570c975790f91824c4caa31e473c4864df15ed31ba23af893356dc3dad67ad8d3cd20}
\pessHexLine{f11c9a7164e669c911b9d21c71abb915672ff53935e5b90cce2f7109ae70e27a9a6354337c9b0994c5fd10670ba3a7f6c04e43894dc8e57802f13bfb0c6142dd05f399f0b2504d389185da214e0a385db799d24bba95a1ac2ce7de95124d6a53e6f21207f20ad15599721ffbc024f442510449ca74b92d7c7e97f019b40e77408c6dd50f397f39096ca66fb97f5c502a634a4486fdeb06e303542880e9b8fec7}
\pessHexLine{cf9f87292e0049ae94736c5b2165487a879500312ac5dd31c3a91c5b424962353a922f67f02d6fb59aa374b2aaaac1030c6fad9a66438871df8e5e23c4b2fc70218b96b31f9ac607aa96dae17b3e36ad2ec9916c77131df498cae7269dca7be8b4c6fd5b6472e09915c81ba403b7d040902f3f3125c7a106458fa19cdaa05aa056e8772b27522a9af491fdef51945b912394e236b6adcb792ecc15d156079d57}
\pessHexLine{08e39bab46ee7c0ba7986a8f8ff0aa3fc6e0d1f08a5bdb06f178f33da1fd88c9113a18fce79f10870db1eb5f5f25d4d746e8dd46afe4fd2a642d9c6dfb2d346e359f95a98704256b3bea9d93371bc77ce5f53109af3bda97d0ffc0cde0c71d2ede9cd824e27cfdb4d3c39a17c65a59fc167839f7ab3c213e301f114717c4d139c48b6c37a57bc917c6c222dbcb76215e1dd72e43e56fd9c8ca5e25aaa0daa003}
\pessHexLine{4b4a2af6566545e781a5f5f47e0097d1e6fc1b873de132395b15e462f3d4b04ddfc2d8438197b3ad064d38fa9cad37c3479ee47e2b0d09ad04461820b78dfe5c9b0f410705b9c3836990654dfde800d030d1033c3bdbe4cef1baec5348be24cb7108e2894c098c76d496dd555d73a4448cadac20334f2445f9ff498affaae81fa0c20d2224fdc80609d62940bd4dcee97afbd86b1277b51b3745cd1ff75ce992}
\pessHexLine{8c8d1c19e7b342d892ed5eb67c197eb4dd2dc036b32ba70a51f1ad72ede6d4ad13dc3dc11033ba921e3446e3c8b0dee99eed3e7bf1e2bd9d181f92aff676fa8b9ef3b2712cdf838857423c1dedeeedf0da677b3b1d5cfff0af21d4304bdadeed05ba5b07ac9b57e6806dcefac399e6beab73af677a1baea10117e1f657f2ad650dafa50b055faf97e31981170c2f452a12e1af077246005d21f34bc796a77eb5}
\pessHexLine{525bbd351c18ebb6a23b51f89860b7f9fdbb03ae78e8a9704531a3eb0eacc677d6fc618b08630e78f147b5246fb4f3b62dbcb1f8f6cbbffb93e42cbcf4d7ab3e070f9388f3a92ba5f97bb528921839fe3df0c5d7af504b030414000000080000002100a68d31cd26070000e513000028000000416e616c797369732f46696e6974654162656c69616e526164697850726f6772616d732e6c65616e9d58cd6e24}
\pessHexLine{370ebef753704f5b15572a3626b9f4c20bcc4c669283777eec2c1688d168a8abd5ddb2bba46a49d5fe4902e41004b9651120e75c026cf2047bcfa3f8494252aabfb63df6648c81ab2416f991fc4851566565ac87a75aacaf9c72f94ba595974f6772ad84fe542d957f63cdd28a72a4de25f91f63e74f0baf8c6ee4debc3839c98fc505edbc125e6de568f4d1877f83f00c562e95f3d282b0caaf4ae955010b63}
\pessHexLine{a1307a2bad577a097e25a112f3b99c8315fa1cbc193959092bbc843921830b65a503a1e720ad70cd37c6e226a2e4af72f8f0a39116a5749528644035407e2ce6ea32fae846a6921a5c81bfe6f04c2d5f57a8d81b1b37d09d2809d1b32373212d197e5597f8509c8885fcc292a5b7b5d0be2edfb0032f2e655153749ae51353db423e57b6a8d18fb8f87c2d858e6bc1e0bdd918eefc5b2b8cddcee27323170b55}
\pessHexLine{28a9bd1b69a30b5356b517b3b5042743aa9cf4535331ae525c7e2e85f53329bc83834ff6e9df688bd9e12fbe3a070d63b8f9eee76f20d9e0139a8273b8f9fe275a4be1f4e6876f4165afe497d21a9250e9642466332bb7f016c68770f3c38fb88feb23a59d171a23348646fc2d6c5216fae5b7041523acbcb2663ead8c8345ad41c1140eff19c5735a650b69aee5df6f7ef9bd31744c3a1c47f653554aedc831}
\pessHexLine{563e9acb055cd0367262299f29f47103c9316eed1ddc85e8a24334bb825a2fcc7a0e17ff0053caa52093ac11736b21398be16075697c3988b1f995b4900fecc159be15ebf06dad99d4896a82495f3eab15da39e085f1e108602d3d14a4a230eb35660d519faa0924fb63369242d2eade4f511ef116b9a97d56e485994bfc851552af3d28066d4a64db5db902a547583bc6ca32229b16c65ab2b8ebdf00319a04}
\pessHexLine{48a22fa489cde612dd8484c3b381b3742811111d4212aa7813c2028a09f62bc77d76859a1db61201a7e1db09d45ce131102dbc7705a40f21d8b00bb433da75d561d5bedb4fe80a3b70e396cf7d5b9cba06282b0f28a7fc1390b015c673962b778471be4db4b4a5d91712cbbb8f28c1060aa228e28aeed8a33bf6201bf4de932cc7465b41823091e890546b72830b0817e35e892951d5fa8a1a735e08e74f6a54}
\pessHexLine{4ed598aff10d0da421d7cd07080a5d2e8a56b87d487b9f257aef20653b73a3254cf1396b37a70f73b2b26a4bfdbe49185aed88f9ce7024dbe6b9a9c496ae4d3cd10ac4effabcddde23d1f2764bef7b5bdaf9a00de680b5701a3564b15fb3e6ec75c5bf2731ad455163d8c9bd311c298a56f486007fd5f65b7a4bba7e1bfd6b1ff9a9977a84f0359c4eb229fe5044b012f2aab692ecf19e1a8f95c34d841f0538}
\pessHexLine{2cd46a3c79d1779ee3aad2f82d80cf45850753487d835eb9507567648bb24b4c387a81c21c543c3e58cd19f2c0c728a68fec459d955edadd4ebc62fafb875243824752827c9fb1ef9d571bf22b269f8566038ecc76f980b8f25254f1c0c2486c9be87524497357972d53949ed77c1093a5a5d4386bacd53535398da38d5f71b6b45a93b2c8aa165ec619e7c40e3836e18fa8d21104aa55abf7ca2f9b311afbc0}
\pessHexLine{6d5b21f3036bd3b8a65659af32872295950b7599b17ae0bc5198a60431e3370c09bf4d5884a6a9f76d0a1d497816fbeb0c096c384625af2906c93d74881dffafe4d123768533c07d597a44026c8417831fc2262f05d646185702571a2fb298ef096689ce9f767ae1f3ab3935ce8733c7353917ac4a4a4582ad2b1c1ffbf8c9eb0a638a92d77775039cab38ad0b85b3350e5bdc9edba2e8b587ebb63d2001afbb}
\pessHexLine{c640d8140ead90501a3fb3a6ae781a1bcc9ced5cc55a51126b8b67ab8614c31966a8291c03e1fc1e4c2c6c76032eed76bb692509f38aa35577559628c627f91d534bcc20e978b8786ef7b8bb0a88d26c2fe0b44bca14376b49ebc58a03bdbf97dc0afdb025256da0c68479a7311d4ea38d6bacb729d226bbf9febfacd02c5eeaa9dc4c515957b3b438897c7114e050ae3c4291ca6186922fff65e684ecc5a656}
\pessHexLine{db6680e7383228e2d34ae0cd7045757a4fac0f1354f046bd6cb4b8260587344945f4ab653690a2386319e0c593993745ec049b57215e37620f5adaa80789802d07ef1d0d2ab47224cb5240e2c3b98c779ed8983c8e9f97b8480e824f19fdd0591f9db80c4e5c3698992f983ee1f01aeb9b5e41ad813240610b659dc49b0f4e50fb0430cdf18657465147839a27e1003d04918ebac435d926fab6cf68b8f38613}
\pessHexLine{c57bede8c2a40869e65b18e5395b6dbb002259278f3cbf7be3f54e31df1aa8fbe5d8afc4264e215f6df323a50f55db1d9df2769fec0aaa2d3bba68ac65d674d049b67bc26cc228fff83b150dcd6ee74a71fbdac452871f6321fd6fa73d859d271f9cef1db401e14417a6d677cf44dd00f93e671f3c70e8b54870da594bbdf4ab1e911f7110f68ec240d7fb0ec2f79a4518546f1861f20678bdd1a26d944ff67a}
\pessHexLine{f8d197a47dc1db4a14e50b185fe3f0d4b3e896b1f8f6c7ff236b42eeb2f6924700267d81fb7bff002ce72fbb9f83838fb804c3a055620f1ba102faffe05fb5fe04504b030414000000080000002100293e35949b0800009017000028000000416e616c797369732f46696e6974654162656c69616e52616469785472616e736665722e6c65616ea558cd8e1bc711becf53b44f1e02635a2b20979599602dc991}
\pessHexLine{01599657711278c10c869c26a7a9991eb27b864b6e62c087c090af86831c9d430ec913e49ebcc93e49beaa9e9e1f72b99260fdcef45457d7cf575f55af2ad6a5a9c4854ef2bd5576fc99d2aa92173399ab445f26a9dabd482ab59581ba4ff07999a4d23cddc9795da95207c1c71f7d20be28b75254991449b1ced542c9549844bf164a57a5b0729d98a49262a67462f6625e9626c52356ae9591762c9e26f32c}
\pessHexLine{e82d2b0ba1625d57d033db0bcd6689546d95c59122d1502f8b4469583216175ee05aaa65863d81ad0b214d62a565a3cadc991389358e9366abf4924c9366218dd4732916a5e99b656492967535161f7d1ce8a490769d40e8e5d357afee08daefa0da425150aea516768eff52f1a95a7eb986095569acfbf0559de8aa2e2e5c80e60905af5dd4cb5c3e56665eab6ab0f687d2bc768737ab2f93349569177d567d}
\pessHexLine{6cd34b532e4d5258712ac7c30f8f4bb9804d4aeaea60cbd75a213645a04bed3292cc72898ccebbd31fe789b570280facace272cd8e15c9ee994c4c359309549efdea01fd0ab68951ace0cfaf4521cec5ed5ffff6ad083778c2a1e2b5b8fdfe475a1b89abdb37df0915bd90df485392841a4d832099cd8cdc0a535e8bf3496f0ba2948af05a6c46412a17823326420bb5bf3565bdc63a1e69d786f62d6a2d9498}
\pessHexLine{fc5ae8ba9849e33692b81a8db7f08254c85d65927925c255635b7809a177513388de13b55455938b714a2fd8bba2537058c02725d5e740f14e84ca47014ab6787e551112c3f670f1bfbfbbc3d98cd35fbd6d3bd81608a07abd7fd29cac44485fc2aaef14ed0cbb08d22b925ee114f8b685f0f82cfaacd69cf071bd4ee9dcddf8219455e387e3b3d108870811ee20c6cb5188a5006557a244bd7bb1dcbc9f87e1}
\pessHexLine{eed046ef1d1fe7a3463e6dc56eb27506dc6d67780deffe880a0ff91dca7d7a379038c3ca88a336db43b705f98952e77b71d51c12b5218ce7a531807ed4ec9fba145a1433b804063f57b6720ec14742e63d69baff332cf98bb89a465bce02bfa9f37365dd823f113c190e42d18b7c23e3226f0f8c430c328d3590fb8b32add7bf3c23dea40d19b525f489262904b91559ad166275fbe68d6252d6629095d55156}
\pessHexLine{b02273eb72b8eaf203ceaf39c774ce526a706cae6e88d0b7e82655c6a1d22ae730512eaf1acba6fc655e6a143aed55992b1021cc752b146135a4408d35852526f13194647a347e1875609e3a14aed739b533bd341766c9698236b9501acdc294e9181e89dfc4f8c35ffefb1f6116393f2226f46dc52fb37d3ce75e9521c2ab89f2c2b69e2163ab478d1fa7ec3a9bb61b582e032ccb02057f1789227ec1daa82d}
\pessHexLine{e5d92365579af8864576620f133a3220a6f169c2b7c903a0f62794dbbe4d0719521964a43401db80b60a4d199b94256834906c54c04bf4da9c3435714f606de4bf9209712e1728af0d1c2c8a29ca1c462aeb341ba7da8750ee082b00244739c498e0dc6fd44d1b7e9de53487dc89eef72052c22e8088003074b78c5086e703770cb6d8d3a74c7ae5e1d2088c5c267a29990c9d8d9b41f99242cf3727158766d8}
\pessHexLine{9eb8e70dca92edda50299ac882d2c9113be92acd78874ce34e9b59aa0ada1df58824c6ef3e0c5b2fe2d174c89d2c54c8a21589d01563204546ec2d89333c08f361db4b5b4eb0073c6d88a51bfc0dedf7f61e62b18f46f9c8579c7ad400276c51cf6e8da89a422e653411eca006ed8bb605de3ba9310d447bd178ef925cd479ee227b2e90da4f1efec94d1d501b62801be7556cd58d8cadcc17746a4533288ac7}
\pessHexLine{7d5d97d7788ee93f43133157472ae72a954db7c67bad1734175f8bd3138b210b3e55957d24ca422e136aec8796f2b0152bcd83926fbf9feb154d88486fe886b14d9fc02998e8014c123e9e8167d36fbe006f624022954e478b14e692966da9f26990ea25cde58ce29e3481e7d32337a145f0e4f772cecaab12dbfd4255226871b9c0bf11878762589429108fd53847fc78760396097204cde87e918af35a5b6a}
\pessHexLine{4b996c06bd3435474369473b9cdbdb9fff153a4514b2b1dd17e8e33c954677ad2bfbbceaa5de96b599cb27aa909aae49f1acac756a091e67b73ffffbeed4a5c71c421569e8cc4fbe7246f6aa6dd2a453b4d690cd2c1d6538a44b732fb1bd426854452e2f6f99956d0cb5d38e12f1a6d298af8ca71931a30fa8b25504eb6f7ff8a79bb669d8daa2b73e68f07f0f6f8699751ac42eb2b73ffcc37bbc6ba6ff1e9d}
\pessHexLine{4e8ed9d25336f1dba0afb7116d9ad9b50367ca1c96313b024b4db966b661d4aea9134353d9ba426c26cf99c4e54c3ea59beedb5b5c03bbd3f3fef0e280464176ef68c867db2f09d8d42cba2020f7ed77ce7fd4460b3783b6411e02cf99cd93e92f4be3a09a38a983d9c54d57bd18b1d13632744799c041e0797079e31add3425e73b63b77ad8227389f18cdebc84a72afaf901f5b581767681354f9c37d8784c}
\pessHexLine{23ab5e555363f47d60c317ad21a426c7fa83dee4e8ba60affa7aa188c8c4c81d16a50dfa78f83a44b1675fbaa5af3c88c9f6538cd4ed7946621ee52ba8e8a9a3db449f43560e431b806862597da79d3b434c67c4ae49d8766ecf763c253eeb5cbd5a45cfa65d910d0a2b730e35adaf170eb77d9d2b673d5317e49b0bc2dde53ddce237c96e934b57897e9760506f17bb709a7e3851dbadf807229b25a99f3170}
\pessHexLine{53a37a88797134d4235d2aba2ecc0c263d7e7cf03b92ae10609c3e3ad093196f0f66c4169ecd603590fb70d0857974bba1d1ed080e378c7514cda6a7c43567e4884aa66d91e643ded2ca357e3327b8f13e338d4b845b166e3de0b8c3007f31e8bf334b16e596fadce9e19c2ef8976e040f0fe8a23791b39a789ecb44bf9db7c429e27a37d27226f7e9ca8deea6bb819ca625022b2b88bc637dd8a62d2134a21d}
\pessHexLine{1bd379d976da305bc5d57b9a1ffb13bc9fdb719d98543ca49b5e73bc67346fc1e15465775c17a1b357857213f5676e98d9cedccc0459160c309475c83a18e59dc0d1ed934f9b674cba21423e748d831fbb88c79494f878d2973aa5bf6ffd79f1ff01504b030414000000080000002100d992885e6d070000371400002c000000416e616c797369732f46696e6974654162656c69616e52616e6b65644d656173}
\pessHexLine{7572656d656e742e6c65616ead58cd6e1c4510becf53546e33ce7a623b22124b16297602424a961083906239a3f674cf6ec733d3e3ee99f5ae23240408cc0905096e281c908023379e02de619f84ea9ff9dbac372190c4cebabbbaaafaabafaaabccb342c812eee4245d28aec2f778ce4b76e784a59ce48f487ecae8a1a864cc3cbe49724c4a3e630f1851956419cb4bcfbbb17d0d3e9e3238e139918b6d89ba}
\pessHexLine{4091ac48990ccd462cb2a22a19055592920d2013b44a89dc56539e9410731957bc544072ea65ad6238677c32c57535259241898a502b7e335e6a6940535464fc0255a387125d1339c453c16316c2f60d2f47795510947e78eff0b07f910fb483da8e39e58982e5a062fc8fc23e9f7c586875422abbf15145f2b2caeee0199ef0d81a728b0f252b88ec2ddd9bc74ca97b731657dd658bef81bd6f739c50ca6823}
\pessHexLine{6bedf53c3d102c41a31c7d55fd9d4f729e0899c1d5b1cc456ed127272942c7e2d6c6414a94c2bba4de8c486ef69f9d420643587ef5c367e09fe127540ca7b0fcfa7bbd16c0d1f2f273e083317bcca4d0123c38069f3ac1ac15f489566384f50e8af0c0ecbe2f4555c059e0799425c818bcd170043ca76cbeaf7ff0f7debab5e59f5edf0db67c21299328fb642ff030cae57af33cf7901a023963d44594635095}
\pessHexLine{467d087b4f8c853318f52172f4a5878ea5ed99b39e3b1d6591f5d83018fc7d786a710a50de0360267cb8716524c2c2d084a1050a6445705c654cf2b8958cb931ba1fe03f540fe06b716820192424552c808752d0506126f8a44bcd0341193cc5309cb2f28aa381cedb6d939e762723057065d22ce37346318f299f0343fe509e4f402476cf4107944f50ad6413ae30f594c93783508ad9d743c8c7183781378b}
\pessHexLine{5f58d452f4aed280fb4619062a08d522cb40e1a645daa2a595f9fef2c56f553823e9a00ab9ba5f8625a6bf8a90b6be2d0977eb604527a2caa96aef1c84bbcb17bf0f4a59b1c07ef71ad2187fa3584844bdec47d6dda5f56164629154582960f4ee664e9d0b797ab87a87184b19894bed1428cd1d38597846239b97e6da559e88943acb06035c94e770e402cce8b106076b341c5d4d36d4c6723ab85a40324207}
\pessHexLine{29c11dad4e26a9a5b78b2e3c1b37650053a09349a331c673d1ab0c8f1f080a7af90297ed8dfd3adac1cb4bcda55575a24a189bec414c60f33313364c43e87ceb4c000bf0efe36a98707dbd0983d3002e3caf907ca68dd63176d78a32ac789dbb1db94a323e7ec36bde15194101734f430d63c0af51c4c0a356f4b161ccc52a05f0e4a873721da3ecedabfc510780b5f7fecfd05a7cce20d27f7b84a0fd849eaf}
\pessHexLine{26f44f36a1fde5e57358039bffbad537181830780257224119162474084118cd7584f39750f7571e024b9495640e6c6165580c612780ebdae87cb46335ee6e5b9dab679c785b3d6a7c2276b609221be21acbb620cc471b911155894ff7a7a60fea9e6a02edaa45a3f9b5b5b9a2d22b7e756189f44e37658e6be9a9387760ff6f35b0e6ffa60cd8a42fb040d83f96edbea96bf635a9b248f73fd6e1bfbfd11e1f}
\pessHexLine{08ad6c1ee6d8391d9efd7b8ba826088e6d7ad81655477e7ddc9ba4788addd0a5064b31cc3793b27e4eca4a92f483ba733dc017783f18ace549003760ad7c4b45eb8b23e2061a9ef7e934c7e6683306ae97af4f04a1d3d0d2d03c47224f177064f7069dbc18bc8e7287676daabdc110ee6216b37d9e87f7c979e719399f32a9df46e70cbad2bf58b315610f9cb38975b705a9bdfff2c73fdf0c8146736b0b0967}
\pessHexLine{516933a93179fc4e4dd0373286aadb60bb948d2615d359d3067caa3feec06ddd3bfad307b616978b82853191b483dff2db5f9093df613f0dba3bb75d662aec81d6bbc6ab4a1669a58c4ffaa851cf517adffcb8b7f5aa5335fdfcdd21be17c18ddd1de7c273980d74f1dd333faf5513633f575adb335ba0fdab48397325bae1e694cc184c69338fc0ce6dbc6fb38d8f4d5e620fc0cde79305960bfc995c83a959}
\pessHexLine{b0a7f5938f87464e2b888c4d48bb7fa19b88e1a84eef029b720c7764967d351cb9f52ae733442d198e686038a0173396457a430f48d38b56a755d7042e2a0486f9af3f86a36682d2a2b5239d0474c00c5adaad6f035669d767549d1d4827c40e7984cc98723b33dc495330524c595ff55c40e88cc992abfe284e0af71b80ea84c730d175d4f4e69e8ba83e999b7e048a29516c9ba99267eeb09b93f12343dd0b}
\pessHexLine{8817313e5790e0558434f3469d0d52eb8c087e757e7fd04c01abc9717bbfe1e2da926a3b1a9b2137f7b61e319286ea4c969aea97bf9a83cbcb2f2131c3ab6315cea2285eb78f8357755c78a1bcec75b2469bb678bae5dfdad9797bcbede024fce466d067b391f579dd67e92289f66d1ed6136fcb6f4be18e8c9b8ab4087a16a62c12494467581c6c3f1c6aae452d45712b329c4631a42b36876bc86bf9a8eb5d}
\pessHexLine{bff93a36eb7ad21b6b836bc7fb8e9b268f3a6e34529dcc80ba6dd7b238146242523b108db1c4e2298e70f37281239f39458a0213636ae745ac712cb29fa22b07c7310e8cd662a3d8ebf4170e35c5d204f3121f25ed01ceec543ba7cbd8cfbaa38c82daa293cfaa5443880ee2d09a94da3e1e6cfd35185a1378ab35d4b4ee99ac1c18120c5e8b66ee98eeebf5210d8b87d3a1fe7af5efc5fe01504b0304140000}
\pessHexLine{0008000000210057ed4664b80800007019000027000000416e616c797369732f46696e6974654162656c69616e52616e6b6564536f757263652e6c65616ea559db8edcb619be9fa7f87b55a9d02a7680de6cbc01bcbb7153c071bceb1668630c048e44cdd096480d45cdce380d50b44592f6a607a0e85510a057ed13f4be7d80bcc33e49ff9fa44e73f23831d65e89fcf99f0f1f6551564a1b782c59b1a9451d}
\pessHexLine{3f115218fe78c60bc1e42fa5c8952e27e218d1279cd58de6d90b565605d793c97b673f825f2c38c8a6e45aa4ac80da6d8192c0602624d31b28c59a67679a65620d42667c1dc3cfe58a152203cde4eb1a344fb958f1895440c78569321e5bc655332b448aa70cd778022acd2ba69911c81f1f0b96f21a0c12323d1346a3b433a53354ed896ab4403d704dd664191d5d09d5d4c5069a9a676014d4154f45be0161}
\pessHexLine{6a689c03a0364c1b21e790aaa229650c67ef4d242b795da12c78fed18b17639fdca205e8111497f289aab8843ac55f195c8af9a715475d95aeddc64dc3a469cac764628edeb256f8c5e703c3da2596653cfb68cdd366b8ec445d099d36c28c18df2a6319ec1c79e6c2f35431740d8cd4bf523c475d0497e883bd1921954c55593586cd0a0e354f89b3937b55b0baa6b04f6a6e12555999255b7fccd18733ce90}
\pessHexLine{e5c39f3ea03f93c98a6961397cfe1a4a3887fb3ffcfd0b0896f88452e135dc7ff9375a0be1e5fdd7bf0511c133fe19d78a484438ed8f07993f52f64702460cdd31da421a11daed9f69d554b00c2713369b610280cd0e38bf40f23f1339729f0889419718ddf34ea8235b8696f2db7f05c8154d8c2badb2a45235047923414002171ffa33b15d2665c33096fcc7f7dffe7b5269b1628653822acd4b4899ceb024}
\pessHexLine{0a6781d9543ca625085a35e1c22bb824c1b30dd4588ff0d2ae45c3234925a69d4db77c4ee4f84bd45827bdf62dc1b52a19ba05694611f6651c5f37a852d0bb2ae339161743bdd053963b39023e75f10dac875b11e4a10980c86181243a7e1853993eeacc40d325edeaf87df75cab92934b3d69b44047012f6a6c224af2fec9a9c1d7864b546485cc5f18f265e08d59c2fffe01974a15a842b06ef5ec166d86fd}
\pessHexLine{ce295732932e9c454b58c70fe14e9805aeffc689c4103eb06f563541ef2b080a864ea2f488d6f1fbe894ed580a29b94ef81282068e6b778ecc01d48aeb825510789396d0848397958dbda7b11c29fe78b2e0066ee8cd7bd42f619c4b085ef95ab87189faf55f6116d90e465a7526bc8a66a8c64f8656d112725ab01596b4e1a896f0ac82daf6976b517259db1ed299001058114849a6455660dabd39b9bd7910}
\pessHexLine{0402c544a915de5b3a5cbff08c7dfe084a8947372e53ac899829622b4f1e74be01fc95a4acc619d09f6e33efd1071ffaf271a2234a80681111dbe8668ac7edae9238105e7acf7735563765628b9dde22f2d0d43b9ebac4679fa80c8372ffc7df3bef93429f5b7d8c7ad2d842a3feb0a6544203d6d600fb6f52186a0cd664b91ad0dab40bac05e78e7d68a90a9e9b0449898ed663c9cc15ab4df2a644ed90da52}
\pessHexLine{69315f74641d3bd42d46db21e81ac93366623ac79789ca51177499a89f9a69085fb4d9a0df9e0cb8ff2ee11a4579f748c0b7ec0e4f0af38dddf8ef7fbc658b8847d63fe464efa368c7dcc574eb549b0689be8397da45991e6dfca9036e392099a94666356a896dc40e01dde703babcb5488761e4b288662771e56b969aae00c36ecf7179655365ab7e07756b1f779b906e6472628b7ce5666e5bcb7872dc7d9e}
\pessHexLine{63b6c735bea12a7db10644b71a6c865d5410c935160be089aea1bea1e989a6e8bc702db54953dc170b5cb472073587aca7c00c6ddeffe99f4e2b74bdf041a262bb2369db2ad85d9bab798e46550bcc8c2785a87a92deb0bb7064cd1edabb70906740c54325b3f6af7dd60dc6077516b741ad10c7c3a0d7741222df7516d1ccd9d3c85c1599ebb62eab6e795e209cea2ccff3a89d2aeec8489983aa8c9adc22ba}
\pessHexLine{9b122e3f83ab05e2c994f0004227b328b941208dd1ca78aa10574226e6887b238c635a3419215e5614a01a73a67204eb728ea03acb34af51ac45c1761e4b83803ea8e0b24da73146b8b5009415578aa0c53a46e439b3786b7b0cebdd21bc7d9672696b2e7b207b85fead50e338a550062350e3491c4a8e35bb436119de4548e5c0d90c16a5ed5693f34c72dcc6be37f6102818444563c23985db5273fc7a2d88}
\pessHexLine{e288cadbe43d12e933d5879c2831e26f6316590e5387a8dc0d8a8fec3b0704fb86ae6ac1368aa2c005fe1af131cb5889e033c6eb8b798a83099d81e704dee4deb89b4bef933076cdadf18c09f88c0ddb17017f094b5caa38f77d0fe110bce67ebf5f8d728663658039fab67058c411d7b617c665e8f981177be48cbd5cc2b255a50fa86d676c561b2a595a6d3d41559250252479c1e6272a748a0e4eebe4148e}
\pessHexLine{56be3b416daa55937ad4a04369d7a0d6b6b00908e00f8e2dc40151ea300f1d3ee4ea845555b121968e4d3ab163dafa85d32dd18ec94d87f3b1191c8e31049b3edafbe8f6f6fccd07beaef0c0b46bca7c198df3cc7a032121e66dc23ce1089fbcda81a1edb0380049a73fd456a31b67ea8377b16bba7fac58acb167b04cf7c00fffc1c1d7eba865b2b5a8fdd580dee4bce087e783bbc97fe3723238e53a952aec}
\pessHexLine{26aa28709059491e8ba1ab9ca860a7eb86dbd7adc9b809ece5f8dd570396efd0b4bffb0ac5adfa341bd4899a193289aec0b63a88663dd91388dd113908d86c905856dd3e60bd213d06b191e2d1d687a26b4e4d5ad5825e6247f3abc867cf09b4bf9e8ee7f38e7e87151acddae16c1404d2276d8631f7ad0c63125cc21684e5f633174d323fd21c9b636142ca54d88bcc65483ffb4bca3ba087936cf8c5ee0af5}
\pessHexLine{261c7cc28ce993eb884ebd894effcb21c826105ced7cb83968946fb2a7488b768c4abc43eb635bf542dd6d99d37e46b203ea1cb64bd616b76b0317bd4f73ad4aba2544f75ffe65708da184b293800a7cae1febb9abc395bd546cdf45a86a1616a91e8119df0bbe4cfa71be3fc2e37bc540fce94da2cdb31f0a3fde1d76b4937c04b7226f849bc4e3370a8bbfbf14f623b24f4d56e07d070273b0b3bbef70df50}
\pessHexLine{065bdaeb0dcbf01a5281f11c66dc9cca804847e7ed9d7d3c82fa4e626d7542a3834434382d5fd7f44e6186cd09834e7fdff69f01ff07504b0304140000000800000021009413df0009060000c90f000022000000416e616c797369732f46696e6974654162656c69616e526561646f75742e6c65616ead57cd6edb4610bef329a637d29219cb4e8b34850ad86eda04681427061a20814dacc895b415b94bef2e}
\pessHexLine{65a941811e8a223db640cfb91468fb04bdf751f4249d59fe89b21c384563442497b3f3f7cd7e331459aeb48563c9d2951126fc524861f9f198a782c9174cce79f2943353689e71693db125fefcc5f1e9d333cd73a679723663867fc1639570ed79f7f63f82470bae5790950a128895d28990cc721006122799c0780576c641ab42d22317d399dd5739d7cc0a25bd316e4025d7b81572ada69a65213853c08d15}
\pessHexLine{999302269352a1905328f05daed295549960698a1e30b96a1409cd0df00597703dc31fb28d7a9322b63045277240ddc097b9921871bb1f78ea726042d8bfe749967193b398c3d9a3f3f3adb47196a8c27a18830413e3258113317de64252da942f9e174cda223bcef2544c445c86512d9eb10453f168c9e36273f95c153ae6a742c785b0d0b179aaf804b50872b0d4bf03c9727ff7cd13b4efe2aa1cd8041446}
\pessHexLine{45c6b588cf1909e917dc3805c6934ac62acb0bcbc62907c3638794e13652b95393b1e563ceb41d73660d0c3e3ea07fde8269e176bc9943060f61fde36fdf837f8577e812cc61fdd3afb416c0ebf5db1f40f447fc15d78a244470e1798894c23a8489409dbea8b705788312eb9f7f3fbc1cd32b5438c4aaf200d4d8321459bffb33eacffad1fadd5ff4ea3df187ae0a23aca6286bcb3e1ad32a291e808fe58a85}
\pessHexLine{26121ea001be64583633109e97f00924628ac06cbae6aff0fed55395805f7b1704cd1205861ea122dff7f38de37356167a25e1571b9b9b20e40b964267cb138978dc148555000f82d0aa11b365ca833693cedf28565a238477f2bb8c10bd82d5b02e5672e2c465282ccf34ac1a040a395169526ec3477d0daf77c4d9b810b93f7f52c248a8031ec70587d975893220cc7078b9a9e3a548ec6c47e0e842ab28b4}
\pessHexLine{9a4983da30d598893057d751ca23ba68229c4d5cdd7de5f80d439f81caf8940584be413a042591205e9f08fb0d8fcb34476a82bf7d3293a924e257b810a568c2bf3d63fed5c3a1c37a1584082d8a971ea393187bd0779e131e21d2e7293336fa8e74a3e845597a54100531ab5f60a6ceadbbfdcaf11921e72f71b57eac4a6efdf617426ae3f06d01de0731c11c1612f33efc7c037bac0e1104c32591a774ae65}
\pessHexLine{cce099ec9c2c8c5f2cf846f708359f0a63b92648dafa04ff6b5c0d2782586acaa9fa8a00d91649fc20e8a1767462393c70b660b0ef2c15d57bcfcbb55850ac75496b2eb08d2ce1cda8219819ded5310d47c82e15af8c2eee96acb26a6ec9d6c825a913f866c87593bbc2f3b291ae9d09dba2a28a8070eb0c0db729193a0d7703ef7ff1ebff00b22104538c8d851171c124f5da96e027553059db067c4618ba56}
\pessHexLine{406f50040f08bdadb16999ac2eff96cc4ee0db8aef76e2d99c178cc0a422a69b0418e0b60096306ca796661d97b768ad51520b7749a143af4465b192530d03925a6559d33fea9aad92192502b36ca88fa2bb48885573295908672ab9ddff86dd56504f08efe91ea8e354215831d349c51f4eed767bbc897d25b8017cc5b241cf9d11d1dff2949ce8cdf74a6967ebaa700f686bbee71f566f9aed9dfe30c33133}
\pessHexLine{66e9896bf9b784d32a77daa708882357f0e730ae6ba034f6c9c1c1a77bfeb837082e8f689f3f38dcf3f179dc3b0c7a83ded1fdfb1b8fc125fea27bce80538d666ed35cc9f9f7f7eafd47bdc1c1d161575faf52d6d46d8c206026eaf45f617b6bfd9fb7c1aedffe51a78d641a47e69d7ee76ab3ec977c6b42ba8189eba414fe1d7a29a6a6a20797a13beda8b3d79dc82af71ed3c24b1ce98fb5b0b38c5b119795}
\pessHexLine{46ed0d2f91cb473977c1074d465de96785c5a9c8ec906b7d39c7ec7cd8f085d4979be1038a81488c34d5734e27cb3bcea413a629e8fc0270207bec9e654a9f2698881a3d5e9d439ca843536434a9e00589eae1b05a2da45804756f8ea83b23e222a8154cfe8382dbce5d8dc22dd9a84d4eefcc1d95c21d0cd2a5cf0dff91388ded570bc45911f94f0b7695f37205fb4e5f9aac4869e2c24bff4699ba946372ba}
\pessHexLine{664aa7fae5e9ea37a7af5f9fb18ab88dd5f889a8343efdf37745dc34e2e1a71aa5972ed524d95dc5c4e048197de836bc4c2ce218d15e8fcb84febfe763f35f504b030414000000080000002100d2c2c0004a0800002718000027000000416e616c797369732f46696e6974654162656c69616e5265736f7572636553697a652e6c65616ecd584b8f1bc711bef357544e9ee1d0b4c88d1560953520097272e02a}
\pessHexLine{c22e8100115683e64c93d3da7971bac925d709101b86b13ee501e4ec4b8024bf20f7fc14fe925455cf934b528eed43169038d35d5d5dfd7df5ea51499e15069ea722de6aa5879fab5419f97c266325d2d7c2a8b57c9e2e62a97bca4abe79757d3d7cbd4a64a1826b91e4b12caea4ce56458032bd4f3efe19bcc9e26d9a254ac420d3b58cb35c6a58690926923053a928b610cb7461220dd99c471745b6ca212b}
\pessHexLine{425968106948833d93195491ae92992c48506ef25805cac4b85c69234390b14c646af410a6a8242fb27015987d358d82204b687ba3b254a369864653d46622dc7e1191b42a20ce16a250264a50edc79ff45291489d8b40da9377f0a90e7eadee650f8f99820ef02784176af19b5c16c26485b6139d75cf59bf342ae88ebfcc925cc5327c99c9f91c8f8a36ee0bd4131aaec45dc983dde26556c8caa2571b19ac}
\pessHexLine{e8a0bd344bf1dcf9ca88592c41cb8047b5347e96d3232462f36b290a339302958e3e7d427fbd3562c02bbeb88504ce61f7f5dffe00ce129fd020b885dd377fa53117deee1efe086af05afe4e16194928f7069cb0144c1a4147901a16a61914512ecffe8ac95fbabd5e28e7a567c0f905dc7a89e7ec1efe820b58ed5023cc6e3544cbbdd1d35e2f2fd45a18f62e0420a9dcc08fa59f6777c8f117516dff1c66a5}
\pessHexLine{6151cbb0685e5b3607b5fbf6efe377ce0cd5bb70de03fcdb3dfcc94e01ce014e5a0b4884ec9c6d51aab84324bef933aa4668876403edeecb25ffe85572834272230266b4962123f1172d5ba5a8df878bcf00cd5108064690398cae4a7bd56109128dd63bd6c625636a8d2c815c4288430fffa844c22322d541020c0e53208059816ffff97769b4f308d66565349adce2a73d8af963181b9fc67d2de339f8ee30}
\pessHexLine{96ae3b34854835630b568a40b29afd422d22dc6fb68550062a248df8bc4ae7591c96def10cb2442e84eb9eb63084f08035e62eb39c90414e7a7e4188fcd4769d666fdf6543b55046fbb36c8539cb51559021298872e99087b88ac45ae27ff45e3a955694acc96474393cfcf9c5298ed8dde898f7681f2e427ec029352532f157a95a932f569e7b84500bdb8f04acf6e840c4a2a0ad716d6a239780b0e32f1027}
\pessHexLine{70aef979c8ae2a30473ac9ed95303082d47511ad944fe98d1b9f161aa324853b4cbbf8fa7ba0f3d2d9ad613ca457418022179f31fd1aab1dbc6df61cec6d39c0fd8658597cde99df4299dab79be339e94e85c8a173f5388d3a3998eab0ce86427a82350e9c579bbc404f70d92a272a13d566f7f0b0d183cdd02abcc2431b02a98a01c861a3dd6a96c37da38716f3be63bcdc3b73bdb31a1f95d2222a06b8730d}
\pessHexLine{52aa62c2288844ba9070c65a9e34ab4bee589460810dad565105a175ce116d12e11c1d879d8a64d9795a524c152e65bfdc42b4e53c884f4e775936f7f119fd36da969030515cc5df96671f1064f6e8035e6d8fcd0a06e4a2c4b49face21b56600ff188310c9f536cfd145c51849e6469f4bf72346e381afd3f328427fe61ec5063506499f9ad656402d33a315cc0597fe23df5cec67d6774d69fbe1b7bf8eae2}
\pessHexLine{c399377acc2b69a988dda092aaf9e8a45da4b7dec089886be33dfd39623bb52d01333d245518b49c57491966d73536ac8e4df7980935e5535511bc64725aa76867f469cd732c0d4ce8ad99ae33fd92c63bc502674135f3d49fd596f4974dc732ee4f9ab261bb15aa8388f38052b508438bb7cdf3c4034e5122c71f706a957e6c9a7c1f216ad1b2de3c66a3b3c59896a11bd465d8276f583682cb8f4e4bf63a3e}
\pessHexLine{d3f29756f7fba6c8168548aec55c0e0ba955b8928ceaa0ec88b9fb4ec31704921e627814782e6953794dc14d6dd2eeab2f09b90e7458d9d044cf691e9f2298ec6c1649086d9598dc00169f7e136d95ceaf5067e9960e3990fbaeabcead866d6e3de0c1e5460b8c8e05b563610b9872db5e274828071e0c9249df695c0fa7bc2927715e24d68bc36bbc330fd7353a69dda85a15346c1c593da6d5b5f2d6a607a3}
\pessHexLine{521f0ecb7c3f14736fdcbff5469d80c4906415180f58f9ea884381162087e34de439a2e9742bf4121dd13916aa2ef969d32b6203da66a595d3b2f9e7e9a036c006584d252f3cd40c5573d50b3eaad460bf4259d726c5991198a876dffd530d8a79bcfbee5f8c77958769db211a544adb906ee53dca191beefea61099c764a0f71662212b3ada04543932f90019a50ade4a2025aa4d49e36e8719e1f009d5c9ae}
\pessHexLine{36fc013d2cebe5d69594db0b28778a68536389c7f5902b118962b64bb0aa3b1fb83db033a070efc7de1c6a43234d76346dc8129c63beec964598880742e53d61d20404debc15bc77795b36d0fad306a2cdb39633bd3fe94c28da78926eb9926fd3b671cb5bf07e04709a8a747daea4c2b7a9301542c70e884907dba528bba36ad7610b8e01d92d22a53fb69b8fca0b9b221030e0edeb47681da7955f8d4ae41b}
\pessHexLine{2c2689a4af47181b9356c6cbbd4fb13afce249739999a15b0451134995ac75133b5b07c95cc45a76bb85c739b68d8bd3b526efccba1fe8286894636e5fc9a49cbca4c99663852e7fb268f308977c379d94658a0017f0f67230b1ad1d7fe1b02eb0a210460ef9730599371c578a92d38d4352cb51a37dc951c9d84c8e446aabc5b19f5e82e0a6d5c812094f7ed9188d6d9a326aadccb66938dd12026359bdb4f5}
\pessHexLine{7a84b92ec19eb2d264fbc276fe6b755856e416456ebd04e7aaed4a679d1cc8f9ede26e06d34187989bfdf6824ddb2b5a063ae5f6515ee0ef00dddc6cb879ede4857b88ee9f7def22735fe5856ed9a8b44f71539b1b4e14499b22da8178e8ba8fd6c905bac5a55bf23f6ee16d5bb1aee4a051f2083eba9d257bdd89c1eec4aa3ed0b6b4f63a58c327a7ab7879433b792cafbebe9befc95c375bf87b1de2140371}
\pessHexLine{3f83ec378d320de9df873e6eff17504b030414000000080000002100a5c56fed730e00004b34000022000000416e616c797369732f46696e6974654162656c69616e53616d706c65722e6c65616ecd5b4b6fe3d615deeb57dcae423ab43c3682a070e329c6138f13c0d3a699ec0c85a0a84be9ba1449f321db531408d2a299aefa42db5590a2c8a25d7655649345bb9ffc07ff929ec725792f49c9f274a6e800}
\pessHexLine{b124ded7799fef9ccba86596e6a5789404f14da18af11395a8523e9aca5805c9c975288b62a478ce4727cf9e8d7f520549592d79e4e45a8655a9d26434dadbfd9e38b90ec252848b20874f99efe672ae0af822643d4fa4912817121ee0725104cb2c86f128cd45309ba952ada488614d311e7d02d38ab4ca4398bd0ae22a2865210291e5e9ac8253d215acc3ad8a2acb6225677a9d7824a240e5220f9259ba14}
\pessHexLine{c04b1e1085615a25a598e57044410b7319c53224aa429587952a3d7c9e0895c0de856c19114f800e059f4b1914552e973229474c08d134cfd32a1332a681b140cae3a02871b714660b3a1a2602b32a5221d123604d32037a77f746a32458ca220b805592b1a583672ca3d128cd80b622848f993856f31f67c8599a173ca0f5f2c83a634899499a84e932abca601a83f45802bcc763a0ba80b5f168b40a724513}
\pessHexLine{7e762a0ec5273799dcf9b9387f349b3d4e97cb53e2f77422cee18012c6e0bbb1e2e537c6927ac6cb6f60fafb3254339c7472890f46a3603acde54abc5f05b1709a93dcfe498747021f8146c4a9b8fde5e7a3d14c468da69ce7b0943681c15ffd1e27b8c259c1c35317fec04fd860248473fbe277e2bb2f3ce11465907fac92f94932d3b3bffb42ac5cb1239ec30457ec09e76319c4e3e2120cdfd14c8cc3209f}
\pessHexLine{355bbaa351ad604d875f2c2be023d4e3c3641db65487e2f6b3bf8ae7ae3812fcb51e798efc4e6f80e2a84ae4752956f0b50037146912df88733dcf131fa9319ee907e003379ea0eff2d2870f0f4efcadc0df33b5f241af69e8a13d14b21ce3d3a25a4e60d3304de6b9d8876fb4453d03467d1ecaa3180681ff3c05c1081f7ee420b711d8bf5a814f36469ea769e92769be144e4202f823f20a4a04ebbd1ee3c0}
\pessHexLine{b34b53a8492da523fcaad9cdafc4b9bdc44f235ce3095a4994cb38f2592f3f0a4ad04981e726899c8bc49df495b204e6d7a982c71ab12331f4a855402c4b7145d651af77716cc080c87060c5225861545a2e21021946b8bdeda1a5e2bf81892584b5224221034dda21c6b3b4029742e24e2e2bb582addc867c6d36e7cd424f5c79c0638606e0d53e350e53e977b699d4ac2c88df7587392fff81e3a7ae3b2e53}
\pessHexLine{7aa48d6799d1f10e58b078f9ad387ad8b305939997dfba8decc8cb0ebb5e47e6f2a52b6e7ffd17f180f9833402f1d95fa6331fad40980bfc44facf659ec2a65512a5f18c15ab55adddc9477bd3aaf23af4a1dff49e814f5c78ada993072d82642e59bdcadbc8e45a212ad745d3f345508a857603745fc31b899a8527b200c85fa14334ba436ee5e5a40e11e7a0607c36e00a2d314e847669b80229ab894cedc4}
\pessHexLine{0809bb3b1652f88a86c216f2d2c4ab265072f42175676981da7e502bf83dd155fc91681c1d268f97596eab1a1e36c68a61651b72d75b51bbba390d3edd7122df6a4e29b63ae5d303905d9f19ed989d63f56e1cd9f0e058b6d6e56fa7841d5001ca3c52329ef9680d18c15422831c3d72aa12c605bba07e0a388b821329f87f04a841017e110e3a1fe470b60d88e24e80fbbff80ccd1b0ec609caa5e153b71b19}
\pessHexLine{db5cab22cc1747206502550e38c86f700758dca607a27ab72323582c63b042bd001deb02e636477bb83110a5c485cbe413b22aab19a0b17b527f5cd3b2968f61c03b0e6395410637e4360324089b0072780724ab77fe1c3c9b69d458f655e93b14cf4a4cb78e4e62fffeb3384ed3d8652231c85e638c7540ecd7e30396b9211624ee1846f6d9f450bca63ded8312ba916b68b55b2b0d10529da5b6c049c87f14}
\pessHexLine{0773e15cb769b8e5803ed1338072c0b94b55f6a022448e269ab124755e7f6571f272ad15621023dd7ee3a03af7f532ff067bf06bd1ad318b1de7f8509b44bd7fd933bc07109bbe165b2904c1421b4f68c30ff0c10246e8918e1e5b6d44a7eebd8329e8035a0c7103207db9b043eb9b48caac041be2d6cb30f761a9e5e32f4f988fa760351ed9ce380ac0a211f996792511fafe2197589d7d584a8f98d922b76f}
\pessHexLine{029aa027df65480d752a2e6fd3ed22996c61b468feffa5c91223cb20ffa99c3dc58dd8a3ba16dce0cc6db48e85ce9a04d528c83eef7fa02b94305ac930226bc097d781475b6ba1caa0747eb36a6017de13ef58954d630393a6de72b03a8ba5afa2e8f6f3cf8c8a661dd0019c7d602173430831012ba0c5785e250a323da1703bd200a47848acbc9680e66a8b08c4796b671ed59f003c9613511550c800b86dfb}
\pessHexLine{04f75240d32ad0bd146010f62e151c15aa12e4882d2212bf5bcf2caa3c8b2b9acabc7d94a7918ae558379f1cbd15ade995b3599a55313c80126ef194d187e925a8e016d0d4563130c93e5aef8a18cc3cde4e3a919aa27d3695633b51acc0c1d1bfaf3dc4570dcf98fb618c92fe3e67f707bd1290b7f1869a4263539693d6f9d7116f964f44ed445bb8d53e582e278d5568f53f6d6b9230cd730989a23117138c}
\pessHexLine{2d8e2913be87beb48dfcb9d48c539858ab1dc582b38e7bd88e834c3f1a820c8d022963ae2d3db93dc3b73517e2cf304842196b2db3b3b4407e9b038ec480bb415a0eb5904d07c38c14b6e164932fcbcb9acc29b61e91d4861a9f1f5936e9b42e80342c9ebacc09879ee39c8ab6435db21d0f27ffc571bd204edfc205a6761aecf0f5bae5716a964038f100a1f5c026201e6261b88704c906bf4132f7047da14c}
\pessHexLine{42dfc0f227763633d7fa50303d064aec54045001e2f4c4044647bd480edc40b8c69636c627b6666d375fba3a8a739767915e41f9fca72d4c036691149cfdbd03da67074c110c1cceaad11aba4252ff10e7c565dd1b73b63f822cfcd875391d235ff51e2c13fd638bdde04f4f10da68800f3c6432107a7933bf4c4bf058dd395bf501cdd0a1d4fce2065a27e827329fdf0c475d8e8f7a3b6f70610f8be88e6b96}
\pessHexLine{5ef9e5556af45a28c9ebe0f6e642da9660f06e1980aef7dfadcdf2d303773d6069227e3f727304050e81af7810b74d3674b5da9696a5f9c99b293c78cb0cb73cde6297c5b16efcb0917438a3467be7990e19936e1f86dbe67bbbbb7441a4af9266a4b8dd349166460a22bc750a5032a50a2108e722a996880ad2489ce674f765dc1f61799d56655691c15db4356ed3e0d32d99babd87681013cd4391232eb4ad}
\pessHexLine{862ce90293a68708dd35ee39f810bf0883f84da66bd20e6eb7d9be61e6858dca6f5ffc42e8db17af9608dbe64573c7321835cc6e3f2146f320fd3c02bb48f3a635241cddf940a4ea383a1e5fbcbdefeef0e247c91c2fd888f2ba5d62f44a7a85955b5ba3ee9af0a9339918471ac063679bcecbba3606e9bde8a91a84a4b9dc81d1f6f121475458e433d986efdbaae112575b12e8d1718c928b1f8f296ff87149}
\pessHexLine{a981334ab5745d9d0f4d72f8f2892f54009c4aba16b08db7cf847181a299d94329728bface9cd5a266ddc3d6ad140c5e8b490ba7192b000263be3b75acb83b466ebaba0372f9288a1902afaa154488dbaffe6672b4950978e287feed577f6f71d49a20302847beeec33b1292be67de737abd4b058f78280851dd5d8aeb58c22d11336ae9cc868f6d17e6dbb94e44581bc0ec4cc63b79d6a5e0647d9703879b98}
\pessHexLine{3fd8de98b4a13c97f87a0418a7f51e805085c09403962282040e2a3086c0e64dc8be926abeb030827163fd253b1d8680b30d6d474836551ec41fd6af393c0e320a580e77cd6f5fbca8d36d4eda3ff384d3c5519d40b972c5db7c1b1451bdf9a0ae2b77d76885eb4dea259d6d507c17e6690380748fd9cf4e5cc3077157a5afd6469b94bbcdd08abbd35ebef0ebc0232fc96ae839950541ac9e83f660ca6014c3}
\pessHexLine{4b863bad9975d940e30195725f57eb9c595a35bc70f566206dbf7fb9edbb43b7f43cd85cd15f90cbf22ceca3d50475318ab16581110a3efff54f2dbfa29aea09d481726c45d5da3057c01086eaadc5445d2aa317af017e47386637fe55fdc0b861444071565f260266f711bbe3906f03cdb3c3bb3021f6e61814eaf0c1846f80b8037d11f3de78d8517d42e79a9c237a4983c8cca15e34904f531f6dedd8afe0}
\pessHexLine{daa62e7aad1e6e891765aea646863c370b07710e547b827ae566a534072c51e7ca79253917bc295889178fc74d1bc19852671d679f84bdf77daeb2d7a8c6b98f0dea225ad4360e923fa0ddadae1ea9e16ef569758059dc8784d7e3448b275a1956f785dc235dca79609656c38527399b05bb174fea5572437368fb429e2d73f06c8056ba0b214ff8095aed228d653169afcf209baf691763f8b337b01bc80337}
\pessHexLine{fa0bc919874339acc713730a7110deed4388101b8ab6e8fd9eadb6051c41e5ed6123c28ebdafd941b5cdba2b8987eeef39efb63d2bdae98e9683ad09ab1762036016ba7d09821f83edb36e17a9699fb5779e083d31d9c3471ae9f4a585cd1db6ae38eeb62ab3ab064ae017328cee5a2d2d1409a59823119778bafe2b879b80782f648ad56571b76f8e85743d01bbf13bac084e7c8d4b42f0c821b43b805b7440}
\pessHexLine{dbb38f3aeb499675dd2fd3ee13e6fc1560a81969b77d8b2b8de94e1f3f5501f3103b4f83a98a5114dc51e6005067421d7c0fdae07bbf78b9a61fd8464d16c97dbb89d879071e7476b75b54c620310d852c3a0e54eab6392f3217b0943595ee202dc8bb7d65b3c73279ed99c570df745a062ac1923384b41d420989835603c876e8c60d2e1af74724642074dcc713352ab0eae84dc5f050cbcdc058c6cbacf5fd}
\pessHexLine{59dda8b9bf0d851018ee6b5675b7410c6df6baadd8d09005c32c29dcf1322fbfe987d5c28ab02ffe9bde600e801484996380d4f77ef0b07edd61d2867712f440dbd6ba82188cccb18c4aed2d6b6a93d09d182fd3aebbe93e3cb251b3beeabea0eb6df231aa54867139b92f7cafcf0956733cc7c846dd544287760bb3b3fa045c41f3f49d37ec0e5bb665421bcf9fe9204fe7d3d791f1c24def8ef4ff0d19df6d}
\pessHexLine{d59d52ae63bc3aed0f17009db0b250ba701fbe62f6ba2f810c183f5bcbc8b6fad6e2a1661db2792e708d2005133d554a7e6f85193451cc06b35957cd6fa2d5aee8eb991a45760ee070aaebf857a9e4fbb57ccb3cf20d559b4c66f8df86ff43e53f504b030414000000080000002100916bbf352b0600006813000026000000416e616c797369732f46696e6974654162656c69616e536f757263654761746573}
\pessHexLine{2e6c65616ead58cd6edc3610beeb29a6a74889a2d8467b49eb00f6d6490c18861bb79706c6822b51bbb425524b519b75da023d14418f45819e736d5fcb4fd21952bffb173b6d9018323933fc66f8cd7026222f9436702459765b8a327a29a430fc68c233c1e4996209d7274b1e574628e9895dc23f48912a9ddf53da991ea9d278deb3a75fc0f7330e196e6b9601cb8b4ca4822750aa4ac71cde093303c98c58}
\pessHexLine{7020238265e23da343429055ceb58859e6318d623937220626132866ace4a0799af19844cb084e4d89faa5d1955d81188f2f49846b300acc8ca3069aca50f6e9334fb29c970543001727979743fc9716d92b6678e9a9824bf8ae62d254f991c31e5b74cde285e605d383a551c6991c091d57c2b4622c4978d206b0597647d5b2eeb04d811f2ebe61f286274e75b833523c4580824bf47de7754b256395179561}
\pessHexLine{938c43e9c2e8008c32569636ea2537635558bc395bbee64c9b0967687affab3dfae32df05eac819f6e2087e770f7db5fbf803fc72f3c1c6ee0eec39fb416c0dbbbdf7f05119ef31fb9562421822bf0935a30ef047d4666ac30eda08808ecee2badaa02e681e7253c85aa8e8b2fe402158e95ca50973e2f0dde1bf82fab2c43e9606d059e1f7a0069256109872f6027cd238d62bed21839d2a4b37cd2bc254dfc}
\pessHexLine{be0d97d1019eb18cf63d0f19a634cf1b68635614d9ed164c88005a1fe690b20cc9b938ac49f19a252c673a89906de68ca786dcec674687294018cf0f6172eb7ce24b034bfcd4efe06d6d3efca4870e69b8ed70b77db5ee2086836bc47d2f17312fc943ff335c0ca2e6a4ffc1d7dad41529a6992313d502f09744c68623706e2b12b1f54d5b65a23335a5bc20ac095f1e0bcc8416e693fd9a5afe46d58c21a88d}
\pessHexLine{8a41a3714a7b35e8c80a9ecc2bb1e811107916ed87f4f320b0d4f33c95638dd9985d427a85160bba96e6e6c8518cc0b5f5543a60a7f29a2062f5f56d1c6c86b8206b210ddabbfbf837febd0ee3bb8fff8413fcd1ac3c0ae347768d7e029fa3ca8ca1212cf768627b1808427de618fc58c9a93ed253b8d02a89d2d2a0a5a035754da6ee1b20624aebcdbadd19efecc664772852e2c332e3adc464b38475932f59}
\pessHexLine{6cdc1ad1d06fbf10ef2c0e50d931cbbd537e9ab1e97faa52be48c11ac19b949b234bdb6f509e5329d92881f40f6c566ea3afcff309be2b0e48438645d07cc3f2537c6b7866dd1e5bc05bbc758169cb82fdf565268a2ece1b73bdc4be0394c4bafad6aa8498ed63b211ee8ac938565ae352d81e13769ed6757aecbcb4d9310fdaf2f00077dfdbcdddee36859e642f1c37a86275d7105a897e557764dc4323f52d}
\pessHexLine{6cd1c02cd96bbe51b7e3e68e3cb490c7817575779c89ba91b53ee67317710abd5d09b7b1ad8d7bebeebde28ef5fceec31fb3bdab2190be5c8420449a5eb92c2b0d2fc02fe0d87520485855e0e769d70d3e28eb7266e219a0096a4df1f79f212a6c93c729155dab4aed14de45020ce85c77affeda8b1e38f5fad1b9e8acac3c8cfe46ab2e396a1b1d65507d854f4e02dfd39b350967a37bbc2956cdbd7c5ecc6c}
\pessHexLine{09b121ef90a2ee0219d8efbf57361b3ac708aba4a56fbe7ed1bf5d3218f6f4c3411b15aef41c615761c22efb6a3a70fbe0f355ef4afc3e13f80cdcc347a2016a44a9ca92ccf57c1581c6c0ae7b5e05fd00d7a76f8bf14350d84837def48f2cb184f0769458d969435d4982df1ad8350e44adb53ae7c694857daeb4a966311ec375e3139e3684e80f0e3a77239c1b56288f625112e8e300f1faac3f518d54c2e1}
\pessHexLine{9ae8eedf70b3a5ce057d2ab37e9cfb986a9c0e106d1c0edd3fc573798e53923d385a956e1b201b04dc0b576e35dc19cc76c6ad83c6e434e3270b3b940de830e186b57d816b1e87c1b355e188d4cb28ae07caeeba7d37427f2bd09372652c20d35826e9501ac4a3189b6d87462be77507a88143f30d5b8a720829c3bbb0dd5233055b6f707a4c849c46d6377b7385d5251fb0592153b657b1d2f57c7bea92b729}
\pessHexLine{87562b760d4b1c44199753acb78e666e2c46e0c380f5a73d0b6e77c31f5b03fdf9ed09ea7cf9b87f212b45fcc9c1965d2aa4a47df07825808575d6296fdc22cdeea15a736a50749b4178edd9e9456405f1b62766a386c5b2fe9e6c6e121ac66de917d7e8b5fe0af95bdbb2d1036ddbf8b9fb1c161f7f63114118d812b4f17e6865c2f3cb2af73c2e13faf789ff23fa17504b030414000000080000002100295c}
\pessHexLine{879a59070000da13000025000000416e616c797369732f46696e6974654162656c69616e5375626d697373696f6e2e6c65616e95585b8fdbc6157ed7af387d2357326d092e50ace31696e1c60d36b69b5dc0408dad302447e278498e342477b54d03e4a1089ca7a405fa58e4a540dbc73cf5bd3f203f42bfa4df99e14d97d53a5eef8a9c39732edfb98e54b6d4a6a467b9486f0b5504bf55b92ae5b350a64ae4}
\pessHexLine{cf95892a559e8b6c994a33501f41fb56c565521c277da3d3db5c674aa483c1c307bfa03746872254a92a6f49e4311959e8ca44b2a0b9365426920a9149926b1955a5d239e13faf6aa3160a1248e5cbaa1ca4aa288b115ea2b48a55beb034912e4ad273aaf2a28ac0b29857292d2a3c803d0b93d7d2dc92c1a3ce28c4679404f4e0e12087c8622922496f5e9c9f6f1b705e85992a0aa832d04b995311e123a6a9}
\pessHexLine{5abc5e4a234a6d0ab7b18d9096f3b98a94cccb627be78bdae073f5274977a34a77a16865fdbe127959652fd66ce58b16ab7af98d914b01d578e9988f739d473a039c224c81bb8cf8c4a090e54c2fede14cac5f4a61ca500a9831fee523fe37b81646d9135f5e5146a7b4f9cbdfbf226f852708a32bda7cf3375ef3e9dde6c3d7a446afe41fa4d14ca1fc4bf2e29a30eb083dc16c2c31ef8044f976f753a3ab25}
\pessHexLine{ad7c8e9d0774011fcf854298a8e84a965459bf520e4baf25bd14b1c88489e946e30fbb5be79232298acac80c8e20f88b425506036654de68729ea0792a1660642489b4d0cd91d886462ce71c36ec466f4aef9db93e9d3edd46f6dc72fa5494b2086c18ae083a109f180e883cef9555b2d131889c2760aa11375305ee53df0faca0e7381e44201a767bc3c9d08858ad5f384d56c39d9012b1aecaa0d6b381eb5c}
\pessHexLine{65555a8a5ceaaa486f39d3a4b9e65c11695ae70b323767648c5c20a1a4291c02a1aef2b8c02a106e515855a172287418f4347458da1767bbb7a5e3ab2a9346450ea7606964a438a76036ce02216b9e3b7dd8b85afc6a38195875347239c11e79673d852627302a03df331ad204bf962ffb65ca3691d76cfbd83b28677188b67bb4b299a64bc96d0dc6935f9d146d34384eac4cabef5987e65d3c1a691da8359f}
\pessHexLine{6103d3ae8687310bf709fb6780e4d2a86ba8c9e1a091255454d9cc7a9fbefce947687471bb9448ee391ef1de256cd868eb2575eaae47735a6fbefd6788b5146b6708289c813df02e32200d32b1a4b91f4004c8d22095f9a24c4e423638bc0591cae3ca96204ae946950996fe4cb94ae9e9afa94093b1ef91ce0b5a834225cdbaa077c8ae806bfe0c113fe21711c73336f412458243be594be50c1facf5da078b}
\pessHexLine{7d008c836e96aa8cc30d252ea48bb6c8255778bc82fa176c398310ba1767e43d017565a9ef21bac0cfe6c3bfeee6d73af508bb9686b935f83274a501c4dae0ed7fff459f9ceb34be47eb27b4c0c1c5471c6984b627061da84d93efaa8797f0e3a34fa6fcf8b958e3654ab00729bcf9f01d3a816d02defbba5b78933ff64b6513554dc96baa6d702d522be11fbe65b69ba92ee898de3f81de6950ac30ba4c5bc4}
\pessHexLine{9b2a53f363167b99dae3d1629ba21d9df15bb759af5ef4131a6b8940af7a6b495d88b1ac293104cd6e6122de7798cdea62dca8d427443560425b143aba0b7a1b4cdc4ffb346e8fe8bdded5f88ffb16ceb794583e732ab28cedbcd896d0715f585a1d8c8312e355d163d2235ad544937da24943147372751eb79ee84219fd42ce15da3bf2d9f1f8cdacd6696cb7eb386d197c542faac7a766db4d49ddbe652cd7}
\pessHexLine{222a6d3971a56486b934c1c0344769216f779d6634f31b93ec5cc07e6d6b2c76d9d9c118131084294c8c766a7bae63e962990f9b1b7ab7b73d73817649a2b48c1b21a12824903b941780d07b7c621f87637fbf490dbb16d5035a2c97181e76ea672dd1e97678b49939152e2d99552db1a59e39a14a3327f7312fd1a8e3b065b7f9e67bcc66bc79b98378bf801f7fafd187c489cfe9118cf1b1681d8146744a2d}
\pessHexLine{1436b61e9f608cac8c487f574a373a3f07d5b40784b3e11a27edb94feea47f1fa8e2ccc1a333b9106ddc23ab3109b6724fb90e9e72a982023c36f40bd2aedc23471f9f780775b1fb8e910371966974458128040296778a2b9541abc5a80c27bf4b460718d5b18aca33bd6c4c490cf4194376a7b2d797b7ed74f2c68daed3c3fa24537b22dfd5271cd502664e067b990fcc7075c9e5029d60d46ad0acd58a5c1e}
\pessHexLine{ea7856a597acd17d8de320d827de5ed2d8f5a1d7a5ce11d439373b649e31512f1350429c0575f0225cf6ecdd978f16f9d38fa74f59a8dff17e7d0f6ff86f9f7767c31ed32811f942d28c4bc84e4b7506f763b75f80b7899fd0b22a120bc6933d67bf1c3d1bbdbe747e3a94f3b5eadecfab04dc48b8c4d675803f563e4ddc0de933adf85a78c757125494d09e6f8e233b8f761b8b0ad7ebbc94f5b7167c9faabf}
\pessHexLine{66b0b7a57698761de49ea107986e8f3cc9e76ee629317bdb8b2079cd3d18b43dca7a06e2e9fbf098343a1ce74d32fedce168773c028b63c391df1edcbe0a368d1597ec655a15cccb5606be5d3834ee2367d25aa3bab43c1c3fb2d8fc15f71052739aec4ec60d970869533a266b1efaf39acfae92db5f95048d2b6bcbfde046da685c934cd1701f71c683d3e6877f77b36e3bb1b9a16d7494bffbc26afbcce687}
\pessHexLine{ff0c06328ff9f7f83753ff07504b030414000000080000002100f888c50f61080000bc15000022000000416e616c797369732f46696e6974654162656c69616e556e69666f726d2e6c65616e9558cd6ee4c611becf53542e362950d44af049ab35b09677831cd6d1acd68060614cf490cd995e916c8a4d521c2f16709cc0b04f0902043e19f6c187e409822037e74de64952554d72c89959c9eb85a199fea99f}
\pessHexLine{afbefae95169ae8b129e6622591965fce72a53a57c3a978912d9b99671ac4225b3d24c943d79f1ecf2d2ff4c94aa967fc822d97c9ea95817e968fb856a64f45244aa994c8e0e7f07ed19c80b998b02efea0c700104643a3b8c567832c44d1d556109ba8864019551d902742621175124a3c95c65a258412117ca94b2f0f072b92ca459ea248250a72858199d79f64e354f5064a14b568687b388362622cd1385}
\pessHexLine{2e591b5050eec3aba584942c3e2cc8649059a823d22eb32a9568ae34209204c225da1ea26e4804e2637c383c9a6422952617a1b49e8fe0eba0d1b9445d21fe89e013b5f8634e427561ecc6b4125959a54f4796b58b1703c0ba2586e35923c36ab87ca9ab2294e7aa082b555ac1ef0e25a24e8855a59827128c0c49d264522384bcf2e6064e61fd977fbc05e7163fa120b881f5b77fa73517aed7df7d0dca83cf}
\pessHexLine{e417b2d07444b9330af4217c6e24c5cf866a8869a416aa341cf412e16eb5935a91c05c10f308cd48c6dd51abd6597ff757d2453a60fdfd9fe1f785ae72fc7afa640210abec42e1b167b795aa7db34a53bf2c4466c0b12bb93ad7d9a278a916cb12e22a03054f3e06e78b173af2e3f69ab5dff54bcd5fdd091bc1111edbd09b30c2f59218250bffd30a1d715aeb5c340f9cd6915bb733cad2061706503b530b35}
\pessHexLine{c2dae239452cc57c5ec81a5eb66427716c89e1287faa5299190ebe0bfffb013ed13ab1668b6c9148665259459225ff48975f4a91f8e616f3739f8823704ee06070688a16ea5495039b406593bc503566034550173205d1290a0cd1c4d9d23e75bf3c81277b349ea255ee91f3d1c194819aaf3094c51d5c8fef7b91aa835cdf796995f0dfd6bec0fa8125c80f8529032473261710b80f1e98a19e0c1332c0bc9e}
\pessHexLine{ecf326302226d4ce3505b5f1e9f0e5edae630cec37c4865fe078e4c2f866a063b2c95b7ffb3730b7de102fb265296a094b426e3f44700627074efb99b5806cb00205a98e02726de76230d755161984de3fe914e49a92c979c462cea6fb05d938fb74768a17459e272b62701d24325071bcfee66b70f01a1e5058fa55b972ad8a84725d954bcbbf705365c069bafcd9a59c6b11245b540c8d5f63f29c21ae188b}
\pessHexLine{ecdd7063f24878b41b398eda43eab6633a34750acd7630ab2cb68da53f858b864cc2bfbffedbe2b7e1ccd4ae6ed84568d8762749e6be2aed77fb8e1a34524ac8b171f8ddea70592a551ff4a7af0d1c51e791170b84c71e8913b1b0806c4e31831a8c199f30127b112e74264cc1b9912559a248a3bb0764bc112cb48e1e449a65a3c0c62b8b4aba40951af6c5d9393918d41c5baddcf59ffefbeb7fc611df0e0a}
\pessHexLine{2be82c278bdbe46b9782b8d06950b57006fc6f0471f015d7347793831943755f8d5c7fffb335c4e9cf6151327e9a179c185bf9b49d979c58983299fc907884c3128e239862d783487bd85502826c36a65a5e99254b651cadc121a5f4fd16f735eae70ec16d2397194b646bb68b2f50eecbdb808aafca6a0fe883304687f62376f0d4433b66d64692b1cb99541437c81a4bb6f6db0b14020e339499cd644192c0}
\pessHexLine{f1d147db811edca00b63e49081e52a97bea9d28066c780be79c3d539f6458fbba3cfc941fe10be0c34aff4907b3855312d66ad928008d573be670aa6520aceebf729358c31200363784d0970f6bef4ef328873682ce298ba68db21dc9d74695904678f3fee2bd3032deafe163a753d1ca203a4c608260265d6e620474344f775a6630c3fce62017a499318ba8e43d9d8934e3c5cf3ac168a22f2da1685d33d4d}
\pessHexLine{48db54d3b52c12910771a272787385b25f210d0edef63c81ab19380b5cbfe249965881f4ab71e1b22441571839c6ac95043819e64b61e47392b8809a38ea382991b18643eccc0376e2761bbf530edc168f3b911b792c6623008f0eb39c8044b38d2c7dca35c494e2d3ae10c2a69a63144c59a8f9ac6fd783fd90c65e28e20437d17dac760d047db5235b4d290a721f1bdf011adf9073db2d9276c7fe58d3fafc}
\pessHexLine{ef2e90b000db4abf604f64afc938f44912420df37090c0bf2d31491472cf5bd6bd744b599bae2cb4c0d79a7d80bc5a2a83330932123bcdf0b9490f40ac63b230f270b8bea0d81b795be1ab0fdf2e5589ef123311d0b50f9cdc6f00c7767d0753fb54940d8ef3705bcd31b350592489fed8854c898fb7041da320748f19c3dc42f8243fd8b0d7f71dd7edbbeda01c8edea7e71aa79f6377a735f72d998407a2dc}
\pessHexLine{d3ea6df6b3f2290797dbef097cf0011a1caa88e625ffb8ebc76e5791864f80fb1a31f38868c2659d0afaa08e7397c4568ba458f9b48be5591a59d478027b71ff1c42af02be1cb89d485dd3e5512eefb48a363f06bdc5234b668040e87a302590f7ddcb621bd6a08d8761862eb1f949a0375097a9bd3f831ab06309a54e3bec345811ee39c921085a6334574f3d2f05b690f54fff6cbcf9faa77ff178d6a7cb9c}
\pessHexLine{793d5f05f62b3d129ab6f28fab3969f27acd5edfb1bc2557644e8cae563221d5226b63f3dbcbe4297457aeecc3bb1d67a7cf5f61325201bbb0114675fc8a66fabd81523fc7424f63e6a69076ad2cabdfb997c8b8a4a163b41b94770a33b43b53d09bfea1432992081bfb87edf8632b610d778fe9c700cc63681ec306e05189bade60bae4e1800ade6c20d760611a0b0ea17e4fc13378cb123724b309b1687f85}
\pessHexLine{a0945722515fd95ab50983339eeb518843ff6d6a8b4fbfb020fd06d1ee48e9769b83d36d65b43bddc032bc4c0dbba13edd570f1e2cbb9ab42b7250a6c65ed8e1fb74dbb7ed0708e64b57bebaa293e03e877b8fe5f7e7e926c707ef9de185fbbdb3bd7f70955cb8a0eb9b125eb3126ebbc7f4cb544b03fc384ee227f6c25e3ef462297927328be8ff7b7e57fc3f504b030414000000080000002100b1f4737b42}
\pessHexLine{040000bb0d00002b000000416e616c797369732f46696e6974654162656c69616e556e69666f726d457865637574696f6e2e6c65616ecd57cd6edb4610bef3292637d2a419cb6983c0ad02d886dde46258317aa9e10a4b72692eb0e432cb252de5dc43f300bdf750a0efe527e92c974b51364539eda5822450cbf9fbbefd66b8627929a482d382f075c5aaf092154cd1d38872468a9f0b960a99ff4414ad1c66}
\pessHexLine{2caf2f6e6ec22ba25843afea9c4a16df885ac6d4715e1fbe02730358a1a86c088752d292485c14052e42245406099334d62b55081724ce20269ce3dd98d709e65199a414225610b9860f24213991093c08995401989bfabbca044f0e6351282938a7099475c4590c52a8365d1538a448a030057da15280fe9d72720f92a6bc2fe1f0b553909c562589a94137c6c1c58ac6b5f67044490b58d4a450757e9a979c}
\pessHexLine{a52c3600bbc5eb0166bb449284267d0cbb6c983b6732ae9982b1b44e218a58e465ad48c42954a66aa7a26a29ca36544e561f28912aa2445530fbfe48bf9c8648d67ab80b3881c7dffef0e0f68afea25958dc394e42538c85a4b9ac68a8ac281a9d09c13d701bbcbc410ad1f513bd67156e242c3c6f74154ee60e004bc1465119726334f0b148e8aa4311ca1a3183bb535c211724410b256b0a8d874129c7707b}
\pessHexLine{ed53a2cddc9d193114ea890a49f316ef9294255f4f816c59b1819bb9d12fd5a1102c446b2cadc24e0051609c5b6d1d68e2c2d661493f2f358400ab5eb62bc13484652ca46e86601c81bd7d875965ca9f60b1a4ef4763689dbb3d1a2fb4cebb61690c2d98ff06a14bd443d0d2d39bf30dca1b13d910993b328e42d3f897baddddcf27f385161580bbb5bf138e6dab18c7dea95327beac40ff45b4ad32bea1fc27}
\pessHexLine{a59b321c91e3e0d8743672e49492359a44ab153dfa509813fcb62569b3eb8c681c7abf7577373087522f5d7256829be2aead60fe1e121ab304ed568f5fffec6cbd8190d08eae14acf0325a2f63f4af20c3dcabb931861f7f786fd476db270dfa3c4176b7d1b916d0de9635ad6e3b56e76084b32fdd001e5738fa4cf7ed665a04c3660ba6f7aa6f8696d2693d6c35f703365d261ec03d0adafc9ee52a9522d78d}
\pessHexLine{1374dbf86c140c7a6c3f4976103c2569cf3cd06cf5e3e07fcf8c7db89d8b4a3d1f3308af6b387bb608e3ee018cb638bcce183e4791b49036b4503a4818a3958fe1a727619b6f61c794a923de55c3f1415f62efe20f96dc57dda2a71377156b723ef5679717d63deeabcf41e72ff1dff0d91a60e9d32c9830fe30a63ff3da205117a00fb6f0476b2b333c8ae2a1b0b5d92ace14738fc9ce448da73957dad30d86}
\pessHexLine{7d73e04afff8c09de107af669e3ff3dfbdedafbd5f8f3d1fdfef3cf067c7470766f9cd912d6d2462673211ceef7ebdedc27d373a926daf6a355423723032e975f0f8f5af01c4217e78fcfd6f43e3028d36456fd9d806ce081e7c3332bd65a6a48d6aad5bf432b78d4c7bcf587b4ee975d90a6c193d2fbd8f91ef8c31d4c68e1083c1b51bc0c31d10a5d9c9a26d178d2cd0140756a6816dcb607c6e183c55b0af}
\pessHexLine{cfac5dbfb781dd403dba444eef89e3d022d19f97fc11f907504b03041400000008000000210053ba713e49080000b516000027000000416e616c797369732f46696e6974654162656c69616e556e69666f726d47617465732e6c65616eb558dd8edbc615bed7539c5e858c695a92d122587b03acd74993c2702c6fdbb45d28c4881c4923531cedcc503fb92a822048ef8a0245af8adc1468fb04bd6fdf649fa4}
\pessHexLine{e79c212952d2ee3a05eab5407278e6fc7ee767a8962b6d1c5c1422df5965e34f55a19cbc98c85c89e24b6db28bd4295df4d47d74bf2ad4549b654df4e693ababf8b5706a2d7f278d7e2ba7b9f45c7a4f1eff042ec0cd8db4739d6790eae54a18e1b48940aad9dcc1aa9ce42a05a39da02df6c96722134b6132fbe4f2f517bfb4118822eb9505ed2c3d0da0dc5c2e65e190b3ac3914ba789ced4486b7aa70d2ac}
\pessHexLine{450e2b23591c6e8ae1f1935e2196d2ae442abdcea78cfab970d2f6f44a16302a45e1cae5054a5353957ad9d5e29b3de766496499cc3ed9cab46c2f5fe9d2a4f25299b454aee159ccf27aad2b8c5e601cde7935abd5cb5c8ae280c5dbca634702eb172f25f94c5bc5a16021a70c068eba516ebe944ea56f8c9e19b16cf4c9673df46ce5fd492ec156b1b5d2257ac5829762fb9914c64da47016063fedd3bfde5a}
\pessHexLine{18c53b82119cc1edb77f0ee1fa35230446e35e4f4c2646aec188e21d9c9d936a1058f6d54b85b1b56c51d8cbe4143644a08a4c6e5f281430824730e8a9c23a51a08fcea0e21a6c700391defef08fc90eca624a90db3c03bd943371fbc33f99d9aa32f00c6a53fdbe013ca5bdb1757205419c22161d5ef514915d918cc210572a825c5a0b7d18d052a60b094f43afad13662651cd33b66900b7dffd89ef9ec27f}
\pessHexLine{fee2cdacf59c96052470fe3104c3a8ef37ab02fd0cc10277b36788b0c507edffb54c4f70e8e8b98811fcbd9e5e225af62e47debd95516b0438e58d367209a9409829b7432147be7f3efc0ab99194c9ae076036707dfbdd1f9b3024594d1a6da295de24b64cd3f133988bb5843932ec238376d098117840ae5126f2e4c0bc97a2aa20977c8a758093f9f3624130444981f79877072b8ad98f6c142c608e4f5e1d}
\pessHexLine{496f31a4337361661090dba6ecf82904fd33f66f18c64ea30fc3d636f31e7ef9b19e59bd9f6b6ae70088d52adf110662b975f86cb1fc09b866bb230f08af79c21888f0172f7596c81b5c487204858a957de5628788b2685478826471403286d2aa62869eeb312eb122bf93a64ad4531d23d6a5a32708ea04c39004752ed07d1da85eaf0eaa679a4cd411e2834ade0816218139c6a2ecd056e89f67325599248d}
\pessHexLine{71fd792bee35f0302b8c5e72208c1419660ec7db71bc5bdac5925a44ad160ac2b78dbee0c29820814fafece4e5e1ab2109a76a508307e5a77351cce47daa2780293aaf72693eae75263d3e20a3efd36d783ed19ada807732e779b027807e1897f9a982b5c7290107ae2b215155fd5852f4c5ca5f0965b6d069a3db9ca4423041f55ee01dc7e65891c9de517d407915a05361a5c5a7e7cf3eae84b7b6469b46c8}
\pessHexLine{624a69807b3a280c9ae2340a6bca9b9af2b05524135d1619012d1ef8fd0ceb2e0bd64117984dd7553423f63d9b8d37c9d75880223639eaa4177af654a6b1578f7289ad394e31567decb369a2b31d45772d8d957bd77289c2e295e732bbd408f2a9c8f17d1b6481a21ee1f7611a15f038782b1164c2a4965a8ba0f98127165722030280241e0f1079b5b8d2bcd2983347ba056bbcbd725492039fa6d4cd02c6c0}
\pessHexLine{806e998ce1865ae6d201b7c97bea85e0cbc3e502825f9c9d33778a20f75ec9238ffc126796cfa98a1224d1a1a3da33b88709d764d851cb2300beaf81de2a38e348efddd348828020c3431b4a43e8ef1f837d2c7d1c9907f862b4a06284a1ac8a980fe5ff29b69ea81f92827531401db099c0966a91cfd22d6cd09d343a2da25d34a169a993308df1d1fd014d526d0cf6661c4be82fa0c63d0a7daadcb573abcd}
\pessHexLine{0b81a78ce830b011c535ea26455211d9d67ad4b83dda20dbdf6893a4341be6546226bbc49b38a7316777dec7b57fff0b6c39c101cf57c67deb68b524acaafcb29a23abb25e55f08e6f6a99a44592cba98bd0ccc499521e5496c8372f2a0af416af63afcc71a59cef223e13c9eaf2dbf131949d51b30a9b8c0106c00368383f5c82dbefffbe67916afb308be689f08053428cca088c2dce0b47e43cfa7f73d0a5}
\pessHexLine{6f70d4a14ed23fbbfdf6afe1f37a00925bc450425513fde1aab13e26da51bdd374771e0d67a7391d368b0e4b9a5583138c80250c3f0c462ceb34e77bfad0b0112068e4bbfdc3df8e7dc32c2b8075df3eeb8e839ed190543d0ac85743e43d381848bb5451a6d668f5265a96395f3d5e6e127b830778722a9e67ba8b377e71bc2f7d1010975c266a3abdfde6f75875db336be82d06287255083a4fe2137b8b8a4a}
\pessHexLine{8dcfa48615eeade9427e6ab68551db8e1a95d5461ca37d7edc8dc1e852d3f7816d5ce0e9f68ada2ff1e041dc6df4982a1b77bbfc4734baba0fdcf1c6773d2aec5b2aec0f378a601b0fa27eb48d87ad7198146acae7ffd2a0f2aec835b4070adfd7dbcda7db6b522da753952afaac420325778d8345ec210dccf4c4a1bf29b65889d1a9f4820bd2e8c1fe5275977d61a6e1bf6e855402fd72addf7e850b646b96}
\pessHexLine{2583236ee8ad0ed06a0b5deba39635d17c71505f233423ba075555fb3e005721675103d1e681804e0fd863a8d68b2ce347baa67ab9aca640ff314c5e6aac2334d2763fc4f80f6a7121fc31f7f498440705b48658c4a93059036c667a6ac21c7ed8164b9f520e87274cfa6286d95bb37a518ddc5df5aaef43f16abeb32a153953b5b51cf0579a5367fb6612430dec0925f706ecb18c158e0380e578803f3c753c}
\pessHexLine{1a3cfae867d51d96c0f011feff889ad95ee9116d03a2787ac7961387c77ba290b0b37d89bf2b220d2f7b70a2a389d49eb34433cd1bb2991ffb972b85284dacfaba13eb862c6584b4d891f3bc26f579d28e7938415a3a8cd2e72b53a64e1b3f61544da6716d1b050480a6e01e4c5b1e0ce3a3cade65c9ee7e1820075c7a12b5c7df435f63ff0b504b0304140000000800000021003b8bf26973030000400a0000}
\pessHexLine{25000000416e616c797369732f46696e6974654162656c69616e576f7264416374696f6e2e6c65616eb5565f6b1341107fbf4f31bedd493d691f231152513060a954b4584ad86ce6726bef76af7b7bc905f1c13f08be0ae2a3affa39fc26f924ceee5e2e9124356d9110d8ccce9fdfccfc6636222f943670fcf8e4247ea5f4a8a785497334823faf9834551e04f7efdd811e70951722c3114c490b0ad4796598}
\pessHexLine{114a82c6d268c10ddd19050c8642323d03945c8d841c834a80058990c22008595406ccacc0180e95494198128a74560ace32c81939aa81c99193f30c9984926b66780a4c23605d64820b13c3bdfb8164399605e3e8d13f71117a43cc04932e156ee105aa40097fa776acd558b31c9a141fd9388f84e695300b594f8e3324ab0b1f6121cd297e42589d67a9a4ad0ad561982194e8e34d98164ef0f614fad08117}
\pessHexLine{94ecdd777046f86cde707abe3cf7cfe1ed1424e43024cdf9a76fa47784af512b989e2f3d8505012685056e67124138b455ea007923fbf9e7afee94c3efefee30250dd704249dd3f65ebad3a1302f91934e108c30014af202c2da299279b85a85a6328e1e1487aefb51049d6e00b0913131e643e282c3ec102e50d4f1fe5e1d1f50489553a5b75544c8c0a4a834e6747c63ab3aa112a436d14aba1ac74f5bb977}
\pessHexLine{1d6dbe0c7d5afd4eb71fade0696dba309c5116149a0a5ec30c52a49f2923d334b5d757e43758621bd067c572fee1bdb5e54a8e754f8f6dd74671521af2b9a2f3615da724de3b1dac19375e86b5b1b95ba79133f3fd529571edf02d8bb66325c5a2d1ddd090a6fbb5d287ac147491b454d9ce80e80644096defede638559a787010efdb58248c2c231c272c10bcacc46457141d0877c530fff27177e5698ada76}
\pessHexLine{d328a294ad6c5b9ec49165b2499c61628812134f2ad09e53f31f3febbdd9de9bf98f5f0fa0147901670bab4535069c498ed939f9d0629cded2493b39cd2a0dc9179cd0a2c69df3a7c212966db37dc42ce59f39eff1946e4f0a9a0266a8ade1660bc7b4967b91f34d847043d4207363ba3e9f9308ba4e7d07dd30a1a6d4d07d08c49f259fd51af7170675b45c007a0a67d74d778097b667ac2832ea14d2fb8639}
\pessHexLine{4a43ab206c58bc3576b4358b014c96fb884e954c543672dbf94a98439bed80b9fde79894647ea0bce88634b8a6859ff4b60fff933f3bb267f3955b7b8b39f1051a70a535e1f8e733738b796a5ab18666025db83e795bee92a97d2356d8e203357cf17b606f59af81672cd174f980ad614a235a252847f67bf5bfab3f504b030414000000080000002100ee8f54b6c10f00002531000023000000416e616c7973}
\pessHexLine{69732f496e7465676572486561646c696e654275646765742e6c65616ecd1acb6edcd6753f5f71ba28428e4623cfd8b12c256a91c44d13c0290ccb4d1781c570c83be2d590bc0cc9b12ca1bb1681db555ba0e8324551a02dd07df7e99fe84b7ace7df331631bc8a27e4833f771eeb9e7fdb8bca844ddc267bc6945cd93389f3fe52f45fb245eb1bc997035fb45dc66395fcd1fc76d3cff45dcce3fc98468d8fc}
\pessHexLine{cbb84c595d08fcf9a6a5e7dba2bfe4799cb43c993fe1655cf336db31fd5434bce52f797b33991c1dfe083ee5256f1954711d17ac6575036b51439b3110754aa06e0e9f7df405f0b26597ac8638bf1404bd80b88596170cd8ab4a94ac6c272747f79773788e3beb38e5db0678034986c896b0ae45012b5e8a82c73924625bb60de06561dbb0064499dfb803247446a84e1056c36085cb530425ca84d5a544ade1}
\pessHexLine{b7b88fab2f16a50fe8eb0da4024ad142dc340cafdf6688683c494451e5783f6844fe128fa9b76503d7b84b0211f698391c1e4d4a244553c50983a73f3b3f9f7fae50fb8cc569ce4bf6f136bd64ed64222abc1992afa12ff8231255cb450945fcea194b1eb3aacd60710ffff893865a3ca6aff336ab5993893c85252d448e1cc24780f76cf91aa507f1256ec4b0ca45b201b186c5c3e53d2485e24dcb9a199298}
\pessHexLine{251b96c2ea465263833462b9bc4655f39704028745cd0a6457cee01496178f16f7e0ee777f8740423b85bbdffe399c2752b060f10847ce10da04a0be86af48e6d454c4be8952d6249fa22021c1e33c4af9cb686dbebdc00d294b38caeee0e4aa16e93669a39c45fa9800ef041caef4e9708abb016283058729accc972b856c7cb0b25806fce02a1ce019a7696471257cd82bc44ef368def0f21211c07fcdb680}
\pessHexLine{604ddbd7db126e150ef0dfbfc85f673f7168dcce173e22b7f36528f10c685f847f71311d7ccb6a8180210a2140765e237e33c4efeef56b73788c2c4f797c294a540085bd540a3d5db022f297cc8b0a65749d87435aea0b12331b08365d022e2f0264ee74133afee2174b35642ecd19baf192b84262b991ba8043bf06ba0bddab41fb21079a6d92e0029ee1a83cc490bbd8e6114dce60dfb74a5c47c8981772ab}
\pessHexLine{62486056202ff01781a6eb84f3b68e512d83a1b844ea6fa834e419a92a6471be9622af942367e5256a5c2aae51a305ea0c426e392a3da90d12854c135aa45c90c989db49211a340c64569a16490f4a908d51717a9a431baff28e7d48d91a1ab4ed48d1ccd2ff8c0e9906d911117d846f56d523f60abd43e3ef95b4b97bfd1b4867c442053bd34ccc0e16e1c512e530337c4c9de4b3355a24b8fbee9fc45a73f8}
\pessHexLine{0c7e1add7df72f9ccfe297688e050adaa9341d7689049d2938200a76195b75093a121659ae049e29f03943e0f522a51cb44e713612eba8120d2e5fb7b832c0b32aeb7fc250b3f3535e232bbaeec1d966f44d22bfd173adc8191e9448a6d25c7a83be2651dcb0bcd1fea7c31c420a6995423060448678182ea9ad91f6397d169d4c35e84cd3efeef53f8cdebd896981d91ada5da373b8bb034daf0dbc93ff0a68}
\pessHexLine{bfbffd933a65d7195d384ee9df4d24e4eab87d2e5dc7594f36ccce0ef7c7c524f0e5331cc8cc4ea109b2f928046368ef7d68483d902d8d7c56e3453b6cf301f9a21115bc7c6f543e34052cf5588c5e37edec6d2a968ccb16a0c98ecb4bf68e4282618b3ec71c9bc455f72a1d3998be8d34192120dbdfa29d2f6fe517b16a63543634239b59b641d361aea66e419e9f8c3971a66491f4107aa7446cc5304a617d}
\pessHexLine{528e53322868dd46f951d05cdcc087ee5e46fad4124dbbefffbd8b7ceede1ba299c2c5e1d6b4ac329869a99457a9f965d6e2c5f0c08d5bcdcb0449ec28b92105937ae10e996abd73b4442ce33cd11f61ef76393455131aabaed44bbcc856d294c41447c9f319e8187478d8a0201f2a8f4e17f51675919e5a94bbaed7b7cc1ed1c9c3671be5b2bdabf5e5cc5e4f4d04fdf3f61c88849eb8fb8cb05299a11a63b6}
\pessHexLine{897fa581305b4be55ca1199c1905227f3823f5514e71751325314501d9adaf4f67700f27bfff8fbafdedcc171919e049d6f8710c2dc02881ae86518e0c5188902a0a0e15302fe219f7893d3e5b774bda9edd6a174959557b2df04209c7e808290018366e2b1db5a8a48d6162730338b0c5691914498f6883704a442319ccecf26f9821c133a2eb882d910b9e192664474be99bf073a6c754f8634c1aae915f68}
\pessHexLine{dd540195da92525c2953be896f77a299e4d50c6f3d8bb401eafae2cc98c15c20d25a0894981f2db52c6ccb35e55272f283ae0fcb3829b65c6ff61e50c4863f359e7b6138e9420c0d8b887514de2afe6bd5f5240051f56231ab488e6446960f1091034b2ead347b21677c6294c7538969a0d8e011dfa80909b50ec55d4cfe014a4b8469c6c42958b0d72bed3a41eb684fd78d2d93acb5f8461a237db4caa329d1}
\pessHexLine{7e8a51c17afe98cb9424ae6f863174c32f4b967e29f26da1b3b88282615f84fd2540b36728a67fc4849292b15afa922045c429d0a62cb37029e7302d4ac7d322f8ca3fe585cb92d25e96842846f24c9d0bf9db66b876064fe38ad55e89682ec36072b80a2d974d25a2a0fb1a74a3f0c51be8538852a83cdb9228c8e2157e8e25a757a3248b71b554127f70e5a71cd7ddeb131f6603ceb8ec9b6860736e4c9bb9}
\pessHexLine{4b9b47fcd08e1c03f136d9c2475595ab52c73523f9a2d287491d503530656b6f28100896b3e3700ed2742a4c4ac44dd6e426a8cadfa091a4956438d186bb0a4b497aae22494c0d5176ab3c4e286584f396d7393a24604dcb0ba47bc7bc7628206d56473a838c3e9e4c157597d322242bd6175665168a6eb06eef39b2610ac7174171982a3f7ce26dddc529530d41b620e1073e5e5981bd2a234fe4e1b8f2a83f}
\pessHexLine{b1649263bd9d50612737f6cb065e197f8f4078e51079f01c95cd5bda09b360a8c15d6aec9ae69ec51ab55bbe30eeb5c22e6c0a3d7823466e2f6d8b37d3d642f7b8a7284be144b35de120047a52591ca5fe030409392d2601d5cb28700996a752468f0193b2e6a628ace461f04e2543da6044d3d1d8b15cb1bb4f2fbe5eeb24ae3c3d3b097dca85f3a21a4497784a787142e1e0c9c5496844598af1ddb77f2088}
\pessHexLine{c89c19f89f7de3f8a24365f45327d3e38b630da7879a42cbe364e447a34b8588bce9b1d4548b081d8600661e12e31f3b66fb64809b3b40d2727ad291c91f4e1e7d59f4f1d7683a33ad035494a681030f8c01d2718f948ab05fcdd1b51c8a43d1db9b3034b5de1c926d3b93769b02d9947a0d9824625ac813b81228b9a6d60054999bacc5b6960d864655fcd15ed7ec10238416525150d4484d002ad791d0d7ed}
\pessHexLine{512ec40603628c266a595b6f3ad6190f8f56b2708fd76950a49fe0c9da32e3dce765ca5e7503091c7d5e335ded07dc63a2a0eb66ae6a8d21d89dc4d5073aeab5f32e9c73b69caa11670694096d1dc4f9c22cdc56781199d78df895c11923b875523a1d385f2b90c1489c60774a706f7180aaf63881d3c221f13627ae30cda2033bb4a442f97e72526620e3ee5d6d156a96dc43c6bf55676561160fa2a52caeab}
\pessHexLine{c87445e0021e3c7aa81b2327c7c3c6c8bde3e50fdf193125098bca484d1f310b246a5330857d891f7d75d531424f2ef83faceebbebbd758dffe7b5406d6ef82b53e945525e72ea9e50ddeed0b5c04051adc5a8a240a02f99ea09484511e54415f3c9cc60e0a6450ed77ebdb8ffe068b15cbcffb581ef77116628c6aa8960da031d63e26baf9f430301442674ab8df7c930e86cd3f5d628d596558e0c8e80d8a9}
\pessHexLine{c7aecc98eccdfd181eea7194e696a6e4f014ae8c8a7db3152d47b197d9adde75040fd1ec6f7aa120b185e492fe93c0e22fed012420945051543e983304831285985f79a0e46253d71129719f60111dd4be50e20cddf45b179c8ddc224c7921bfe4ac2a035fd1f88b7ef24e7d42d5067cbfbbfaaabfb4a930acf70a0467605407cf54838694fa427ec22f077c44466ec2c8fba46ccc90d39670be74567ccddb66}
\pessHexLine{507ed69a4a3450e3e308e949748877bfff9b176675cad57e8d541a8a5e89140f598438decde7c75170b53f49c49e720f7284bd46688a3e445ecb3b9fbef74b0af2dc3db18fed38f81612e15b2ef8715bffc0e00d28ee45a893ce0ca3f87724ed687ed4bdaa9db455c35d41abf2b83666f5eb8cbbcdaa5fb4dad5c57332deb41f4bebb64bc617aead71e22c9ed56963a554174303f3b6383360572a5340eb1113}
\pessHexLine{170198ea6713175eb72f63e9366733e9d7202e21c6aca56ad112a294527540c6ab35a888cff605d5d78f492783d2eb0dca66c5c9b43cba4f91cef2d1023f52d470f0c8eb0cbacd443752500f860fba54a9b804a7041be147f2e501f26f3edf05524af87ea03e6a1dd02a50df011b93418a9e89203ef4f2e881aa03f9a71831d536c8cdd944818495e8e5e4d08b34cd0316f4245baa585011dbbc272219e1e46d}
\pessHexLine{559dbaa292aaf4eeb157ac76eddb4f706ba7832b4fcd8e28910cd0a94e65d5f45e28bdf8b0834bb24d1062c85c092692a19e2a7f5103c1da5839e2cecdba413b5162a808b117ad2bdef56ad6104f7ac61c61bf251d7bb7c1ab4426c025267a77ca6c5d7b39f55969c247ff560748ba5215bb0fa1bb78200907b0dc2d0da4a778b2724cb69f22e96424bf2fafaeb742328b01885407dcf2a2036ca4d7a9705795}
\pessHexLine{fe132d09be3ef92eba7b84cb90e53c85f9be06393d0ddf018981f07928593d74384995f895a83752111251d72c51a545ded0c3287aa4c7e5b3200c389717a997f4aa44f7b015872b4c5f645a0b8fe7f0b97a1691e9f76868602fe921de63025893e0a1e2a9f895d251c5ef4374819d7cd8e261d3e27792aa816922fb79701f8f22d69b370ba3b2362e6ade4b0ad7be9e7a371895589d73f7301cd1dda1f52e5d}
\pessHexLine{04ad6c6377956734ed4aab814ed13b8a4914ccb24ebbfeac678f700169be8a26c65a96ee93e91b79f52fd9bc911df307674bf5e6412596b62aa6c3b5d1f8615fbd4889a97ee908b63ece51129b2d052b943ec9c738e6a1287d6a4df2446f3f75ce85362d9ea8b77680a953cb0a46e9d3737a9a99087a7ba9ecbfcab7e4f3cc043df80af3b69a53af961e6f5e6d1b7abac926db7253d28b2eb51add7dc91a028e}
\pessHexLine{26fb5288d43cf2e209d5f211dd5abd40cd63dc8f7ca9693566c0bc9189e02a6ee5c30d0c262a59c9d7b22fc3081d5c480da239bc5a11bf0a16b3c747e75de5d16f5523a38191f77ad679d837d599948ae8774ea7ae0eb247eb6cd2e84fda99739a595e6cec80746316ae1d4e9d5842b6a3ef9bdaf195747d560715f4f30b63e12f48f1552b583587cfad2a43b7396c1e4ec8dee2b96c0abb95836a5bda2bae4d}
\pessHexLine{bb7053a9f82badfe87ba2eb278383d1fef34eb245419c753b84f388cc56c3abb3449ee88d9e8e79b05469c643da05733db115b75779faf4c943daeabe5e9d9b2533837e7759ae7f52fab19d44fc4b56e9c8f74fa7d29f0bbeeb0a2bdce1b680843f7507a02aa64b663c0e88105a2f1d69d71af70a85e67a8ffcae26927beabd00f5d7bdf7f91b1f75c2d02fedb0c229c8ff748033b182fc82bee85dd971e5ea5}
\pessHexLine{19c5d80871b8e3842e240548974ed154c9d7dac14e0f38ee113bddf89d22753590acde1ba0f1629e130c85a1be173da40af47b1df4250c657acfd3f9ff01504b030414000000080000002100810618a64f0d0000c324000021000000416e616c797369732f496e7465676572486561646c696e65436f72652e6c65616eb55acd8edcc611becf53744e22256aa45d1839ac35366c498b085162c1eb00068415c1}
\pessHexLine{217b86bde2cf88cd99d95dc580011b86748b03f8ec1c0c240172c9c9773f40f20efb24f9aaaa9be4fcac24db8816d8e57417abebf7abaa1e99725137adfaa84a8a0b6becf851d5eab96e7ea793ac30953e699b65da2e1b3d3242f8e4e1c9c9f87edde8274d9d61eb6195d699a9e67eff0f499b17663a7e90b4c9f8d854edc5428f4fb0331addb9fd1bf5b1a992e64269f796aa67aacdb53272aacaddb137ac4a}
\pessHexLine{706c52a84c5756df9e25a5292e549a5499c99256dbb1ba7d675425a5b68b24d522d596e824e4a85ee84ad9147f329c3dff64a19ba4ad1b2b1b7bf4e0b5633eee4f9599d54da9ae3389ba9f34cd05d10ba3a4694d6bea8a34bdad3e52aba430592fb3aa2b95a8a918c0548b65ab96565b2c43b365655a054abfdf2499499d9a3010d897bc761e173a6ed7b57a59a92375f5f5775fa8608a27585a55eaea9bbfd2}
\pessHexLine{5aa88205d69e1449a50222ae422cb558fa2c99ab453852f817887847aabd7af5aa4de6161bea88b7ae5e7da94ca402b1fa036dd3c62c4833cf4d4db1b9ac54ac261fa83f26ed1842d9659aaa83502d541b8e595465ae5eff70a88e266a7a01be79b2d2aaa8d72a305e6048f55cd4c0534e8fcfe915fad0931cd14b9f32437fbc51cf55bec15cc182b3bac83a5a5eb38bc2b4b1995975effd0f944588c64951a8}
\pessHexLine{a760730a823421fb2fd4dab4393efe59cd96d8854a08c7a656e67da5cf11860ada35b382299823ceb720e3238447eb79100d0573837cf2244e75b6f70da8d347d8fdbab21c4db0ed18be1977afc227d7d1b1af7a4b58b201f3768739996168030705d770f127c56b93b5792cc110133fc70611f2d6774b44654c3fe1b85c3805c3d09921a5ec5067bd15c4aab9fb94e64935d7e4e4b1adea5405fff937692261}
\pessHexLine{25ce0faa5b0828f84302644f18d8b10dd5a1c482e3dbe8199294f916896defb37f3e8c2560491a7c083b297efa91c362f35382c42428e86c68d38422dc5c82950dc787f4a3ce46a345635694d9c974dae8957a6ce0e69765979899d3a3ec13131abe34ddf29d3b2a536672f88540c6a7baacc16166ce8156971ac6caccdcb41671b8d2b0e5acd11a76ab810cca1070209fe8488719695d37803008c4b0e185cb}
\pessHexLine{f48cc94e74fb16e18273ac3da0233faecf55160a85c57b01ab462b13984a16c7c0acd578660a04c3c0bae763c4813aa3df938370b421c6aca9cb773052b0a82dedbffad24407702d6ce430cbee8a146ec82c025e7dff0f92c7702ecf544e16674353b1a968290089897273f5fd3fb1e75821e9ac501c285d58adeeba3f910719070cfc9c51a8307a6f610d41019d99537a10f0cc4c635b64445dea7982bf92a1}
\pessHexLine{a4249d3fdaf1d4c3174bb37a9b8d2838b76c04d834f3dcaf6682bf1ed40736ba7afdd58e63d7b946b954aaad8f613984a90f19821553addc6ae741465a6c157a06adab953a1f6071b258a0a69d2ca75cfdf579cbab70091e9df51812737ee97cbc68508e9bf66263cfd01e2b24abd38b58c016fd8273e7c8256dbfb5c29644a0991c6c66b57aea858f9c6e51aea37c75da93c9c197031e77452b715d878c6f60}
\pessHexLine{77793afa59ccb658752c1a282e86b503c3f6f6eb55c6018623d7d738f5d40bd4b1359d89a3fcb40f38df59103d9580e55b33735f80496aaeb7a87fd88727427af5eadb33ae705d8ca9f348ad053400f86aad497b9d9d2c4b2c8bf9bc1152a0ba3500640ebe56cdfa7ea20c59f61f889690fb262410d3cb7ae8bb905cca38c87c876a97253a188ed738c9b278f059b08db184832e54b38e0f833499e35b80dfd1}
\pessHexLine{16b4fff42f01f70832b26ad0ecee4e963830a503f58b98180e90e64cc5838c38a397cf3a57be218ff8b8bdb9b4bdd3c7a740f66e8cba08f571b9564f59ed88cc440fa72a699d45ddbecd814dfb7c38214b19b28761245168ab22c4cb5fe475cfdf87efd03652678862c76c695dcd1b251d9a036836db3510e30c30308c199a742f9648351b0db1c421c7be447f074372bd7fc855bdd16d828e25db1c759eeb0b}
\pessHexLine{aaf1899aeb6a490d8d3573224250126e436f9a274aee0946ae014045e1010463c3a3168d6dbd581609f7ede0c445078c0f9f9511cc94164b1e7768f0b82dedba341bdc3bd86ec639e16379c879f9394d10c8086043d5b5ed24e891fabccf7a5f49325342213a9d49872b186208c23b02c08842af0712891a97450302610e029e1cb59c3828631be494e78b465bddacb46b24086008770ce38e6342a023e71942}
\pessHexLine{1dd2e45c3c73bf6ba5e002a85e2dcb29b4423e57049aa651d85b36e4ec2a6d74c2ed225ed14d047f26593285861ce1a01e1506e5bf96dade4f769fe5f04a3ae8ab39b20d4ed42f30f9c2556ded1a3f9be63a5b16381fcd3f3b885a053b70cdaf9e06d9e81ba3e0d0f595f8b91fff68caeba08c6038c394c80dc22f9c19bb8c7c409181d7c79d3b111d088e01706ecd6dc3c94d5aab21fbd8510c27b7dda96d6b}
\pessHexLine{6ebb96cfe660b33d1f92211e93a0d22291168d1b4669ab1c561c70c9d463b7d368bacba0eda0acab9a1bc04f66e4c6c7046ce1d85e94e5b8950df78e16fabe61eccf9347810308126cdc1cb0f354def2a0c68c980fbf2289316e9ba44218ead03d057c007a7d4ab6fb02b72cb167b1de2cc21311c0255720b4ac03326d037fa9db2839ff377dbed1f3908d83a1dd48957a86eee84ca7a22145564025f8310f8c}
\pessHexLine{ae93f01d283ef4c44e2954db2da6500f93eca81b21312294515e3a1be40fa275a4a30f636ad97da139ef14497dcfecfaa88133ae31ffa68d06e657e724849b8f09b494a056d0b54b03de9bef610e4f16ce37142e40ad8c609eba2b134e62576007c513f454c664ec7dba3e75a36f9e7ad7f301487eb21704eb6ea3a4e6c48cb3552b65e6ff0143ee46ea2b550a0e44fc61a7db94652a0c8ff86a8d8cbc5d20ca}
\pessHexLine{307249bc918441f74638417504a3bf3bb2ddc2218d2a4cb903878301883282e36180d0deed231fd088ae41bc478367444ae40323f2ce8dd04a0cef263622573aa08e14a9efab1fcf977cd7e96e31fbdb4bb7f07b28e21e9fe8a65c8a2b7d192c178586586dd73ed06d6d858e86d3aebf71f0f50c034b5d2c3918cae43955cfa218a5b59ecd4c6ac0c7aaaaaebaf76775c30c850b4015a591dea5c7a2ae9f2f17}
\pessHexLine{5db19b1566311c4ef68d1bc3db01f177b8b3f2e61b0c7f630017dfbbeb2e0bae5ebdb6720fc0631652c0cbb333a7ef116ae7fcdda014912868f8d67359c92ddb23674a8637d27e1d0e5051f0c75e3b1552268a16fd58485ca2bc3a753724cc33727ff228e758f1e94dcbb1cdcdacfd4556efae9897c3f929a0d419235e3e9adad06ba5ac1bdb80dc2eef06a06725dfd42d1eb2e8567ad33db799a7bba709372f}
\pessHexLine{9b73ab0b379d0d99c918e27999fed687f63618f9bb411e7ac08c6795e1e841335086eeae31538fa2729fff94558fb88380475a1a282336eaaf9d6a062ed6f30d27f73b74f134b815e8a60fb9fd4ea696aa275e8ffc23e7a49b4a3ea16143172896e83753c2ae9a9b5eff8d8cad9b963b61db2655aa23d7133b58e36f4cd0eb2623d721df1e64ff607a21bca077d00a5b1a4f4a34d14beab0dd61955ecb0cd442}
\pessHexLine{96d97824b3525a1768a6095d0a44a6a50e99cc8f261c0d7683f985da3739c49214dc4983aac56f01d48d6f548aa499ebd855325b2f9b74a3954ef6d53034f5c6529d11aec9ad837b87cf2a57be4ebab18859e353707244a1fdecf026a8d43d1697cc865c607950619d419310b5e4d9e13b97bcef6439d36e20dac619100d97aaaef80554d660bb48d9abd77f6b99523215b938f14fb2eeb813a17b6ca93e3afa}
\pessHexLine{84da03210827db4b683007a594e0ed98b28acdf650fcee00621d3aa2bbf78e997b80320c5340fbdfbe07cb058737e99b00b1e1cde301574778f36497f83d217e7678edcdd194ef89f67801fbf594867282c94514f30f055cd44628c9e8ab23bed28d2c34ad32be439eb860a2a12fee4231513e5e4e647f83357597dc5462528f72edf8ec6bac06dd0349beda6eb787c0eabbfa8a5b10dfcc077dc15afbae5de0}
\pessHexLine{bdbb3273a0b885af3d28bab7981f750dc1a5c76dbc7c798bb979e84deb12ad84962bc0bebfa284109f430592f03ce4f498f44cf73456c3bae7dbe28e8b2b2201b7bfc22cee6411e8ee6b19ac7cea45346532e7d1474028e6cf8486223b3559c1ec68b7d173a93e3f9a505dbbd8cd3c2a745ebc0b960878f0df6f8e2650989ebe3eead40d879d88d4f22a1d6fcd35e7382447f70dbe546fe46638251029683df4}
\pessHexLine{c6de6cee451de24b3a015b3d4f3aa1ffc8b7774cdbb90ee5ead1bbd9c669f9cb2d623267107a51c2e93ba6be14aa916bd6bd89faeea8b3516c327fb1102bb112dad9713d43e9a5a18fbe992423f5970f3450efb395c9d8189dfe5d1b71ecd1dec3d66e4c4cf6c0da8ae39679bbf99d3371c87f73d28c561109c937141e424ea462260e00386b6492b62186d16e1efde947df12aaf606aa27741e5c321378c9fb}
\pessHexLine{642536454ea780ae633808bbdc595ed4e7ab972ea107e70f680ef7d3b437c22e0b6991a589692be6c748bf90ebe383379209cde1e03a60271182fc6068e49cbf9680511c5edcbd17bcc5831c70740ee07d0369ae9b155d5d1fd49da0e2b5be54bdf3995c4e7ecea937bbbe62fff9efbdfbf9a89090404a59e785fcf8d4d9c27d7bb9b58f8a75da093edcec865b74cffc1c9775467d2933a32f52b797a594eed9}
\pessHexLine{e8aaeb68a4abecfaffe3f33f504b030414000000080000002100be0ff2822b1000000d33000026000000416e616c797369732f496e7465676572486561646c696e655374727563747572652e6c65616eed5b5b6f1bc9957ee7afa83c04ee965bb4454f8c441627511429317489117ab30f03b951248bec9ee90bd5dd9445270182ddc16026c9431060771f938759eceeebbeec3e273f20ff41bf24df3955d55d}
\pessHexLine{dd24451b48f6656318a2585d75ead4b97ce752ad385de445258e3399accab8ecbfcc2a3557c52b55a4cb4a56719ef5623de5d5e968d43fc90b7526d33859fd4316cff222b54f2f651525f1b8ff5a4eaa78d2ff499ccd7bbd27fbdf10a3aa584eaa652113b1909898cf4415299117d33893c56aff27c79722d69b8a48c9691267ea50e419cf02b1a54c7a2576505331e615985d56329ba8405485ccca19164a31}
\pessHexLine{5559a9c404ec892a17d5db5c94cb71a9aab2d9309e637dd28bb3693c516520640692f9927f5691a150ca740116e6a2a0c397e26d5c45f9b212d3f8362e210dd02b4441ab30a92ff69ff43299aa7221274a4bc808f047e628f6f8aa972f5426ca093ea6e2fbf1fcc70b852df2a2d40fd6e56e876a0a76e05cadc4892c8a152943ac6b84e98d2a398e93b85abd2af2599c2871ae8a4c250d315af70a0a8959c73d}
\pessHexLine{391e17ea9605e765e250dc7ffe2f3e3ecee24c64e2fe8bdfd180381c8ad93213a1187e2c06bddea2886f65a520b919e4338f21ec9f99b5bf105ea9974307c263323e11fc01cdfb7e7e273cda2ac3d0b027c4fdefff9308c744389ee1f3fecb2f45497acbc481500914f33410f594f10affc3892c55292210b5f38f5e7c2c4a18a4f804c483e8fafef7ffd5e67291977cde16a3771bd8327c69fefbcb2cbeed43}
\pessHexLine{8a154cad66e2ae7f0b9bc6afe2a0d9041c43ae69b351f8be826958f3cc92d21f9624f2f10a9ca8bb4ac4f8dc716ebd34a8894108ebcce949e18708c3ead76b16ddf9c3bb9a3db958242b315a8eabd542f5c12cc62029cb75246f958862d0b1523b12035a7cd75f14b0d7a25aad9fce4c1d1ee0c11fffe78103f263bdc53b67dd53cd9dc85335979824b69278b74d4821282d952b1fd9750a7f8b4279c3b72a9e}
\pessHexLine{4780aed132155e6d3920121fde7ffe35a635ba66a687c2d33b4a51f2965ffbb58835f30ec5c01c845704e93209e34a6d388941d750dd01f6ca1d87d17c57792593533d9ff9de641674949d076465602a9315e484f124ae703e7bac4922cb329e0098ad99d023cd6b18a772aec27c164ef214b8484185a878b3c3a1911344383f1cfe1558d484fffcc5e1508b1584fffcb9a67cab05c6cb6ecd220719f4cab365}
\pessHexLine{362173ea5fa859f532bb5545a9fa71f6a9c2284ed50504b3df98c25955e4e07e25a2173837421e017d3f9f5dc92a04813ed41e594b09edb1b1bc782b3e316c6839113324ac7259d86d8df2c03920d6f1dd600d03ee0096feb59095888cb149446138f5278e31045a2f815163502e1714fd03c3c6441653e6820618097864c64f033e71f7c1b55896146ea35ecfdaab0ef390930ef3bb0c561cd7da96c37a5163}
\pessHexLine{6024a6e39022e332910416cb6c96275361a7d6e8650e512e53985b3647989f91516afdc422ac0d5461536f436860617f5ab308a17f0a9c8b612d434bfc654ca4342e011c5fb0a06be756950c1609528980e3970af2d98c2487c55a6058be09aa287309b130db85540b8cbda27935b27b118dfd30cfa78d14c5c25867748c6707e2feabaf5d21db87676dd9f3346fb0973d3e601f117bb059ebeec66b34badc7f}
\pessHexLine{f9cfa292730e5ef82cc52268117a83d8006206321c926f064474a07fcfe8f716507d86c4c83904d1f60f5b189a00a24f34b0d21853aed53aa1c362df13a39fa956cac9f58b3a84e889675764000e9469a0d6e7b7ccd92d85f6e930cda714db1022ca287feb00212d1b60c1acc853019f87018e43246ca10849d23a1e2e3811c5d79f23ac2608141f33e902543245beedf9d6095395b20f8a30f86e4819104d9c}
\pessHexLine{44329bab4d5216272cd5c10679fe35809fbf695ee187ed5074bd8d35666bdd7e189cce789156c4154999025fa242fa00f6657996a9390666152b4a4bfb29abd5e602be4362d126813564d97dae2cb081ef1070396c9312ee367b5dae3157c3ec2dd271bd204b08e3a05103b1d1e29a755ba2f640c624c656c1f9b892f06128384a8008511c44e7d029311d2d9c6324b298ab8e3f1e09cf6334a9c762c874dcaf}
\pessHexLine{4c7aefb8869323353bc27d82a8020c990d9b4ae30401830b098a77ea0e408ab0c620c40558cd82154e5d3440c800559f4f68788ece3b966cb66d6c979cf69cf94cf2c96727a8bd2ae744e37ace05cdd978e07aca294d790033bc7ead019fe1c311f1843786e39fb3e0f6bc8bc307dd7e8be39fef5dd42e5fcfb401f793f3e082b17f9cdfbdca17085824621b23f9fc21f311eac2d51183cbea2925ec2d8039df}
\pessHexLine{3b6db1b6c119d9bb94cb3abe1a47f008971c472bc8f9214daf83572e13b316483ab2b2f23b750db023abe8d4f5d102d1698dd8160500354edba0df103ad88a17fa40e0d9a3dc2b93d509b8300fc585dfa232d845455bca264aa796d21a001c04d1e0bab79555c6a58453e1a432ae53635337406f43271ba1bd8c05f4f8c07f1facda75680db5aca3adfb6ca7fbec6161b60e7052c72b905b93e024286fac9cbd}
\pessHexLine{93fd03ff7a1d9c3799c906d64c480aed7e7b70566bafdb62d6de7b45308c5c34b1ecc02546d3c37a61c81306bdadc61244cf900aaee582a66df5b34b712646e20a4c997c07196144c9e1d3230a6a514abf62b34b93cd95f13b8a1f97187afed1de31a6c0f13fa388f26640510d42b8da3bc3b08d34231aa1a8f86660f3bacb373aa378fe119e991548f2fe831eec8dda0f3fa2876f06b5936a6bb8bc640ccfdf}
\pessHexLine{9239e88f5975ff4fbf14e097391cd4532f1e3648e69ecaaba99ac453ced89fb2e0f980e099522b1bc6f242f710d6047d79194417ad06c3eb8e5f9a2006c6bdc6fc2e7df7dbb16befa32d076ccdd7dc0f9c653fdde17ea35d6735840a552e138a62577b9ed18a06507c6f6ba68d9f6b92791d443fbd6ed25ba1b1c9e1506b416f1765d40bde47064175319c21339d5d31e37c42200a3f2aa18f24e1262bb570a5}
\pessHexLine{f3359f35ed5bddd615a68bdb17af518ea572818149b29c2a6e1ae20bd7dfb6f74bfd630aa08ba6bbcaad5b6a095ac2234df7c30b28aa640ec56bfcaccb2612308651dfe8f2c6d77db597d9625999ba64ad65a41b8e6339f98cf210a71b98c4b326df594fa5989cc0967788be750ddd3e554834ca0f3f9b2dd77e292a7baaf69956eea9fc40dcdd7ff58715913466e366579e2e197022d3ce973e0d63a1b81bbe}
\pessHexLine{e744977647715cf0b11cc0c3b6672b8223b3de36dabcad84fce1ce39abc64d749f40afc4464866d54dcfcda733f52850378f4c365d5bb7510ed2a7cddaed12643f5ec419371a6cd3e965dd68f2bed7d80e5b95d8d199ea76827a6e324e0c45c410988785d0ae1ed968d8ac9722f2fd3a5d37cd95b6bc4c178617ea6e65f3eb75dd7fe976bd3a6da8fb2f7eeb3665d73a58364b8688d7c3a2b6a40f6981dac0bd}
\pessHexLine{c51a87dd56a66d2eb73b6338ca2d705366d5b58640822b3e0fb76b96255d6bad18a43892ec370dac649e13e0a61ae2663249181ce69079d993ba8a6126323ebf50b72aa37bb398fcb114397e5030d8407a8cf032896a04a48bad71a25eedee1fb5f141231695556312c12639915bcc60b11bda48637dbbe3d541d879b2ee0791d40d72be0aea530ba4112737443a472c9b5b477d5a92cc32cb8ba92ac09b49f8}
\pessHexLine{f4955d4f4b4ccb799127ab2c4f6399ec73c26102544cd129c5342ce6460d35ed8de0ecc9fbbdb3bce007502b9862f4a3b68db8b44aa12b4763836746332876e8dcf0b71b04447045da2db4deeca5e3feac5038132610f35cfac1b9959a1237d8f3f28937c26344566468b4c7e5933356af357f960e2a2be40cd46adf190970c2b8a444425b997c7c708414d884b791bd1eac73416f64da7394288ba3bab5bac5}
\pessHexLine{799a8c7197f1e819dce6a953f77af844b7f0ea2aa3ee2d760359809161cbcc25a7a5adaee7189368d033e18d1bae30d9ecf18113343c0e86721e70d8ae3bd954ec35b19df939421add789cbf81c6b64461d54915d6c36a3bb08e4d0ed08ea276b4bd6e531c33e9c396b0a99fba817347e8b4d9c8f03d66ad7c5730a62f5c4b2360355f36fddaed22af5973ffd1eab366f5d6becff821224f8fea1ac6a4d36ba5}
\pessHexLine{4d6dfecd846e79b3cbd0e9f9f1314d686ca62e75e45353ace919ce3d852d77355e3262ca716987b97fac49448642c75575e46acadf664bd30bd73b9a32806e67736439f21b7c47249c3bd7e3e30dd7ada6b0eda2c3314a46aa6e193dead670f4eeba3dd8a938f84110f175afe1f19161b21555082aba374863bf5faed254dcffebff62991137777edf3bfc3ce2f863f79ee7dc915a03900fa468efbe2d595d84}
\pessHexLine{0f11fb13e435b6fd5786658a912d19228961c10c35f71344c33a5d58d6af7cc0f134b09b7c8c32aa766224afeb1ebb515e2343083aac9fae7789a72a3399ad731d3536ac3197dec37a39abadb55409724b45125e076e6d64863b7aec5186b13dc10875ce10fa2ff8ccd3b852a1ba3165b37c74dd4a771781dd3b20b6031dfd43be7bd31dd790af55e87fa74f6dde50b0d96ae7a83639250debc9ba6cde58a741}
\pessHexLine{4f7a8e75205dcd1f858c38e667a7d3fa94dafd3b116ebd31bae6d3ae57bf2741edfa3048a4b9312b34e27644b7ad661d9ddf5578a78a5c5b1bec655b97018f02a324574dd1ccb91ed0ecf29b32a6f905c0191ad04140bdc2179b3be0ebc9e190affdfc2d2c6e6adb86bed37cd5ad323abceff2ae9b8c61eb9e680ca0e36c71cdf0d9e419d2fa89f29d3e4a54f67a9db48d2884d650fedfa56e7f4fd2fe9ea4fd}
\pessHexLine{1f25694d505b0461102d4c3ceb164f751815a33a5dd1cecb2b799ded77a68b44a52aabe8bd555b88ceb05e4db03ed1857f29d3a6b8aba242014992695ffc2301e1f38fc4e88fffad5bb401018348f3291283027038d537b0549cca5b1927928a512affb87654050adca998e6291daa043496332a2e2f41ee480cbef51cce09d27d717aabc05db99c90d0a96e751aaff41a2e309a14a16313bd5cebbc4dab0bdb}
\pessHexLine{56adc9c9cadf06b4c6cbe95c913bc26d6b7ddadb547b91c1b9d2e16e20136be9b0fb7e4a42a812f0af377aff005676c3e67403e612172b2cc025207404c9eafba286c196f3901c5fc9b8e8748091ca9140760c81c73ffd5b6724a85d82300b2a0a44099ca85a9862f1609334b04ff9cd9be18313aa6fde74e879f541b0a5df4722fe87ced0a085470e2275560eb73c68974f57ce7b3b6fb6d44c9b756df3ca2c}
\pessHexLine{3355d055fb0d9fabeb17ed1ac85eefe9bbafc646ae285f61036b26b9a6c8a43145db69cfc94dc4b7f78e8f9b9dbbe5d4584e9b5ca6bcb1973d80084a3942fb3b9da03555e7a40f5f471ba7c9b28d7789e54dc044023ed6750b0593204a829b600e304c5379174437f89fe01ba9c98023fb398380838b51bb896ce898e5489de7964223c6960f697c023ad7927526da794707cf2153123731e756ba5b84b77e0d}
\pessHexLine{9c742e7f2da53521916cb8f66458a7361f814c76ffd5bf3f1b68b45dc9693c116f73c43c23f0d170f0c6bbffcdafbe933d7936b8ffcdaf415dd1df2330e413c17d1d107a85ba59c605870917ee61e47df274142c22c9dfaa029039a19a8afecce196db9864c25889c8a3b265aa8ae666cb82b1fd8b8ad030e50031df063f239bad818f6cd9cac6fbce1e31eed748b9f68a8b7d5b573c178f859dbea767679d66}
\pessHexLine{00cf6ddf7cb275eaab4fd28b7760af2cf97a5f5f65fa6b2fa3d24a399d064c09aa05d6f16ac3ddf32124582fb7555715c548ab155ce5e13fd1f80b504b030414000000080000002100bf86c92ab6040000e50b000026000000416e616c797369732f496e7465676572486561646c696e655468726573686f6c642e6c65616e7d56bd8edb4610eef914e38e54743c1f215c71e74370962224457e001a6a0e3a62}
\pessHexLine{45aec445c85d994b4927773182c0065ca449ed26409227489f47d193646697a4481de54ada9dff99ef9ba5c8d7aa28e15eb26caf85f6bf93255ff1e25bce924c48fe7a93ac78e908abf53d2bd34c2cfcfb6cc51705f37f2c125ef8d34ca9c29f88ade35c5ebc807b48f852c4a284322db84e559640acf2f5a6e4092899ed6159a81c851cb6428b45c6515c7058abf52663a55012984c1c92ab42ac04660689c8}
\pessHexLine{b9d428f2e10ddeb3b8dce02d7f8ab9d620346c34fa2e15ac0bb5e5a03731098620f996170edec7a9529a43aa769033b9079624989ae6daa4c1b215462ad31c7622c36005dbf97071e9489673bd6631879fbe09c3d3d6bca9ab731cb5e612fa3be760336091a9f8677025e47003875ffff0e0e60e7241673780012c8cee6b516a909eb128a81163b626a3a3897b3d426d3718c8afaebcc7c0c343f0e8ba74ba0c}
\pessHexLine{e0a2c7cf7104dde80e40c64b9891d72696c4db9c3d81eb068f39fa87c3a70f97874f1fc19d3d0626962d043d795ea5d5e8cc3c87668693cc711c8cc6da0989be015ec2ab564a243e7cf8cb489a901fff04f798916702bbadc878ec78f01a17e8c1981fad4f75a9dac5fe6ced2943f0a45b4cf9e5ab99d5854423f6e16136ac35e7b788542d4ab115e5be313abc7f8f667506b3bec06ecc45862c89321e89e592}
\pessHexLine{7ef24d86f13cff0a5c3ab1a708019f96e0fb5ecbf32fe8b9d39ee7d3e88967bbda1fd3c5c28e4578ed0432beace3174863c9e1f0f9efafa3215a50279865f0037a8998d62a9ee3b0855c993c87d486c3e77fd076b18f6225cb82bd80945cede04113fbba59de2120d0b1caf98a0d817cbee3859a032b4d47d1903f21d7c1fd8195be5425e5afb08af2590556bf01e00ed92c64542d0883c3698544db97a52874}
\pessHexLine{79d2d7eb5105b68a5ea6c784a16965a439d694b4ac2c32dba4eb77353aba22d65a2e9cf000ada61d7c8674eabaaf24132ba9897fd1a5bdd5191b1d0aff65b86f694bdcc0ecee7a34183f0603e3bb58660dfec28901b6b4d00b0713aab1ce136a7e84c3c9dc9c69d287df7e5fab5d844b7658fdc5d15a315baf113e344ebac671d28f053d8d34e1b148b86df7462ea939c7e2ccadc1ca19ae526caa07295aa535}
\pessHexLine{c6b47af9aa8d61d82579d8ab1be3156a5f99068cbb1663b4e864543c5f04d356b76c70429081d0206c38edce06d3ea8cea31cb62630010214b8e780bad9ca8829d43a242a3d6c2ddb88b38b2b0d83daf5c4fb631c0225768b22a5a7944cf1b5d20f98d86652a4dd6929452b4eba69eaf7b3276bb9070ddb8f2e60e69d10280e763775364350ddd62c62e273cfef76f75736eb9994583a84034b7df8dd39d1798}
\pessHexLine{b4695131fa104875cef0f1bfa9b8180c4e88670253e1c6e330a7f5f2d6e66f4de755a35ab36b4d6f605f4b9ac45b885a72337d23c321100848873ad56aa0891219709db5c46aad6d33b85b90f821c2e8cba6dada7d6e67c8a27927df66caf568fb0a3f72d6e0df1bd6bef1532f870025eda534ec2c81673daad1683610c2766038637674bfd66850e1d568363a70da389be5d43e20c7fb96019ccaea66bb6797}
\pessHexLine{9429d8ec8f711bb4447b4c71e4d16b144ebcde9ec629932b6eae6862215570dbc3276c79f5f49dff6a082c201c8e6fd2973f50ff07504b03041400000008000000210043c9261222060000ad0f000018000000416e616c797369732f496e74656765724b65792e6c65616e95574d6f1b3710bdeb574c0f4576edb5921845113876033569e0a26dd222057a081c81d272b5942872c5e55a563e80220d02f75614}
\pessHexLine{287a4c0f01d202bde7eefe13fd92ce90dcf54a96f361085e891c3e3e0e67decc8a69a18d859e6272518ab2fbb5b27cc4cdb722b39dced59d4fe0c79c43396552eea4a2b44c0d39189e56432bb4021c3056a81164464f412b3445349e82504565416720b91ad91c54d2116a28ab948c2d420e732d100a2de857ba60a918426178264e80a914241220db011b4ec06ab412a547edc2ced58e62535e160c11beffea}
\pessHexLine{c1839af5377cd1d105475e437ca4f0a518dd2fb861569bd24f04c307d6e0092ac3e13633667107b71d0a0b2b874f7906732e46b92d2162b007cb177fc0f2e5eff48c21527e24c6c75da140d553b0770059a540c0c117c040389cb2cae8601b60e4394c6b620d2492db22ee74d053daf029948514b6df5cc746d44983db01fc3b37ae8fe45027710c071b27650cdb6e25806542de694c761fe154140ee4ec26c4}
\pessHexLine{76b040eb4a655aa60d1e8e98393c44f774cb6adaaf9438eeb3343dc2715614720143ad46a66746cbe7cf213a7bbb7df636c6b9b3b76032e9bf04c43605c78a70972f7f83156c3eebd377c3d4881f39b3524c0b78a8b3ace43609874b3cf78430bf32469ba4d073cf6bcdc3565b263fc8bd51305d77eedef2c56bf2f0c579e9e7b60b4a20267f7213eff1ab03b9c4a909dc63b63b64a5fd58173b1f6985b60f1b}
\pessHexLine{08444e56981d7d8cd709ba71a5cb5934fa203f7ad988267b0793782d1a575c73006b9e6e5c8559c34f2ca61d81d53225a02a494c88377ae7362b7909736173b47a8a1295599f693e5c1c893a5a8e9c8971b773c1264452638a82b9e304f35cdd82a40519440d4bb9e5662a14cad360e1c42f13a6b48041c88dd3c3b90636d0c71c6ef49cd6d59e9ce381f41c9ef49ccf5e3f832741839e4194d3e035d8871e7a}
\pessHexLine{2ac7ef37b67ab0fcf535e6ab8bb347aa76f1f2f417906e4a2517ac70e2f44debd73e5cff1c4d6ae74a6e819fd0a60ec46dbe0904ed97affe5649be7cf54f58e60629be323c0582e070cef08c52b727fa65c1877e96fc86f5047164d24ca3dfae10833c913ab9d5f7f00ea7d025f2a183fd857e70843100acd1707813af8382b3218a12060c29e99b2ea20f9d003ce6461fd5c37aca470ca1f500554211897192}
\pessHexLine{8f71bb9a2c3f41352a7dec0f877d9df515771044a4e164f8f1cae9903eb18fca1cef718cde9544d36d465919689efddb623a264a0414f23e1f3bb6b4eb51cdd385dd7d8c5181557cc7e750a6cdb492cc857f28b26b557cc28de2d2155b9af5fe4ea95cb95a38d0954abb2e9a756509b260c2602261ea90fd31370b28b10c539ee1a1eca2e0c0fc9cafd39d7b1a514b6b44c8c2120a89253b45b5414943240c04}
\pessHexLine{bc2281888162e05e29bfc2a7815ac902ea34fabecbe807b97847718e720a8befb4d296ba9396a4a838f6d29d176871419f55bc7d1d2f68971207411ebb94da542871dedfd4e60ca31fd12cd0090535a2e6c6f70d589720a2fe01458de8bf6708f7f8efcfb5913809b0efe4f7ce0cbf6cdde99b004dca32732b67ce29b235175d731b6037a65c395dd36d3ac2f9765b6ef17e58eafe3ebbb1a5b6d07d5b11068b}
\pessHexLine{482b5e7763ab383307d126b53cfd1930de12fc47596fdd56c74c56eb8d4c099f22ef838d73d6cde1ca8692bf1d048ebbd71d706b60b7b53d5cc4a35869af3e789fc96e23ad4e30721654fc920ba98d833947eb8d6e47d3fd5a0503dbd04234e637c38e08116d087edf9c840c0872ca4fd8d0f6a73aed538f007911a06bb10cac0ec9dc8768970d4ad71c48ee1ef81322df8dada562bd803a8aa6d5a025deda09}
\pessHexLine{f3a19b0822f9f492833f75c17889ff1a1042276e4eb747c05bf817a55f26397d7492e7229480508af1be501a568c2709763f1b0b05361eb49f44a7cbe6c2a797a8938ccf5f01c6908b31b61edec565281fd4cbd03df4d214bb28e18ebd3a36f66f65b8386e2ad2958df7dd6a56dd9dd7f9da6aad36debebba4f3563981ba937645ebca8a636609857d92cff0f34392df4df27970532844aba747cfb43b3e2fd5}
\pessHexLine{48a36e4157df81b0143a7ee85a1d7f905d2e62cfb0dd67d4c538a9c9fa4baf49dfea373d07f6cdbebbc879f3a2c1d6bb686acb1b8ff80e34bfeb5784bebb5e5237c98dd9bcc3b12eafbfdbfe0f504b0304140000000800000021000b25ad6a900900004e1a000019000000416e616c797369732f496e74656765724c6966742e6c65616ebd595b8f1b49157ef7af38fb10a59de971322384d0cc38289b4c4824}
\pessHexLine{605905898768d22a7797dde5e98bdd5d6dcf6c12090958cdf20408c4e322b4120b7f8077f827fe257ca7aafa667bb213908836ebeaba7c75ea5cbe73aaa2d2455e687a9289e4ba54e5e8a9288aeb6772aa42a5078387879fd0f9d522e12f5a2b9dc9b2a44286f94a16d7342df294d23caa1251509827892a559e95944f49c792160560ae4674f870908954960b114afad9f9ab57a39799963359fc584df5205f}
\pessHexLine{c88cca103f117daa669f2d6421745e9476c0cd7ca58b2ad45521a927df4a144a4c12496f13baa413dafcfa4fef0783484e699eab0c805e89dee72a2ba5260fbf940c87e4adb63a2fd1d9eff19203d3391e1095a3542c4cf72814a57e1245e7e9046b6873f30f5ab58399a8c792e160b028d44a68c98ac80b99522917a2e00e4fd9bd308bbcb96b5f3a01ea1d701a459baffe422d302584d9639a5c432695e922}
\pessHexLine{a718ad58ac24c52b1e09f36c563c296666d14a24663c8c453693a44cc7989283b969098d4518ce53391383412da5555b90c8a9fe08dd758f740250da3dcacd4d6d929256b4f9f28faeb36c8ee404dda3e70f2dc7c2624dafeda06f051ba5320daa0caed8ed809deeef41bfe0ade1b4c6c1f2025ffffa271556bf5eacdec5aba139117ae59508a136557fe7132d70e8cdd7dfcefdc08fe79bafffcea7e9ef394a}
\pessHexLine{1756d3fcc7223c17492947325129745cbb858275e3f9a8bc4ed3e1a0b3dd67c54865496ba1484da7b29099a6b725e91d0bbd87d0e82c8df36863aff53e6f370275558ae9ee53f38a9e9fc953128b45724df129a4d2a49cd6375ffeaee7310ca47cdaee6640e5cb0b1b992a5b549044d42e83e97fe0c085ac6b1bc26d8f9d6282b1eeb431c9661451f45494b22441deb4caa889251a3fc68ef3e18e5b97557ac7}
\pessHexLine{8d3f82378c2611521587b6399ba0358776a3dc21e2ce4e10f83c80e3fe1ec2b2fbae7c08eacd4fec619dce6d4447d8eb992a198543f1160e62a1f633508b47ce78ce2f23076a6c03ef2ccc14e7f1138a27b5bbb6eeade0dec534b9ddbf275b0bee160fd6c1f74500b3aec2c4d7466d7e3fba61451bdd5052b70fe0be31c0456bf8899ce2d71a7ed7c85df63512791edbc6528b437ea9729a1b33296726b318ed}
\pessHexLine{6fd8ae905d2b91fc42aa59cc7ede5274954df324ea4f7071f353a18d19592ec33f2209cdfe01105b09bcae08436366c7ec30b18c2295cd7c3e96b2c298c030a7e82b650b6707c3468fe2a869c086c3da0e56a8c01ecb48cfeb011b74310260fb7c2cfc06721914cce517bb59107fe122912c82d084eedb0a94b174991bd455a159d1191d3f58c23e9cd6306e3fad8198dcaa7bcbf1eade924d518d415d37df52}
\pessHexLine{75b074ad155a553f964ad42f88a12b673a8070f3aade06cd7b4b9c514de9ea6cc9a2661894e068ba3a5c76c2c8e29c9d3ec631b8a00914bde8e706d600ea21d6403e0d12dd8ed76677a3653509d0240f3a352978e8ef2e6e072f9ce358092a8a2bdf49b342305d986c3ea805e40f23e5d6a74bf50f0f0fe9476a8543e6196ab4bc549a6349680e5e76072edd523453044dc8d5968f2e555284b20f96a38a0dc7}
\pessHexLine{93f43a1fd81a8f52515e8288b3880754416be3eee5885e6aae17cb0ac751ccd40b8151d48750005cb22915f342cd144ad001a81e192252a12c4de1c819c3d59bfba9bb13c3debe84d8a948b6abbb7ffff9d69a0fbed03276cbdeda7a47cbed9b9bdff84ddac4077ba9f19c1ec0d9ed006fe7ef5b807ea03658edecfe847621503ad9cee92b08f302cdbbe65a6fd9c447ab531774213a8c2b18861b63ae65090c}
\pessHexLine{e99c758eff7351d90dd55bcb9352f70a9498e3e0a4a3ad7bb4eca91cdfb5111320e5c8b088c9da290404c24e3601557a746480b9750c83fc6d4f66b6b3c6b78c1cf7b9a39a90b7d8e7548d800b7b685e966813b9d2c6ef609b8b13938878d07a3fb7b23ccbe4ac33cd0c20bdad6831340cc089101bb2a29be2606a35d0e7520fb29643f303bdb25a9bf9360d9a93b50911a6ac2718db9eb303c02fe6369d1cee}
\pessHexLine{c96d6332e78c395b452643e7192a8bd7ce181783bd241977eb5954076d09cbbe1050e0bb638aba9037891144c37414a38cb000fba0570dc18287c0677be17f18580c43e2add4ed5e3e75ccc4bbc2d1f2ecc22db1c4f9ffdac710f4a7b98e69822c1ac6b221c93215497288fa4da35f429208571670f7887ede52f6a18d53bb9670d3c807f20a2cef381bf71c99cd9884401ccb4a645a69a1910e40efe64e4d93}
\pessHexLine{bc028d83e42382ab98456bb859bea652a48b4416a3c1b9b9fd9b0bbf29200ca9d7934b998074b0da3c0c5425f3be863425bf33305be53dc6b7f701c3f5357f5dca229349f74ebf9fc262eefc499ee59a3399d8436a8ebe8ce230f483075ea33d81421c192f79567778c76f707d5d9b8bfd57df107fb9e5892870313de12ec4fad1f7ef8652af66f6f01c3f9ac83ad88eabcb8323e07ac766f44df2e0f84d5390}
\pessHexLine{6e6e7ed525e6444d7739d59c76b7cb39d5f69fbbe6c1a1ef001e41b6a5a1d225331d7480765d693e32ba2a17223b2f8a9cd99885698f62d571d6c8f23d98c04bac1a2e8768f70efdc043a9a0a24abaf71dc0d589a6dd7373f34b267cbf4e2166c70f668f9e36ac0e013074a9a2d3715bc6e8ad197f78429b3f26d78e9863769eae8ecee8916534ce6786519d7f1c1c19392d69b3d96b95b7456873b1e8008281}
\pessHexLine{a41bb4acfc7a79716af996ab4c1683ef903162b8ef893dbfa3a6dcb437c286e896beb921703ee73bc2edc5cf9089bc238141f3e3a55f237718d2de371993d9334e3b079fecdeb4fb2977655cb2b9ef70e19cf0652a0c6dfefd5fb2eeaa9b75ad22faa5bbabcd634eb6fede7e3db41579dab9e57e7cda4b9bbc67b5c25cc8b178d9730676b21caa149f50fc459d47ec3d1c37769eca2242bc2f6491bbea849bed}
\pessHexLine{6c6bae1e2759f117a7b7b8da692723361eec21ff3c7525e225a41d8e748eadb71e06e00bf1f2733f7eeede065cd20a4cd20aa226ec41ed6b3eb2a36e47c1ed8508d26d219b578718ff8580f68316df0815940b193ac95a4f435a744ab565cdb21d3221735217bad4223910771f6e9c9d35c3709bdffeb5ab1e83f5626214242625b4cfef1fa669f3b4f7f9c9b88940ce602763f0498cea7f74d4785f1cfafca6}
\pessHexLine{c632998d5e4c3ae0c0eabcb23072c7eb79d0cba7530e2431ac27b1a337e036387886c5c61233e6de63df758cffceb07d27f975e71b69ceb74ecaa3e0c4c16dbc75de09fbc8d8626b87f6642c671db74c47013f4c3c26decb7507c30e9a6ed0faf9b9a3ecb58da5ff0a7fcfb5a71797df4dbe6e519f74399ce6f79b874c203abfae69b3cbca9d2bd07ddf4596951c72c7cfbf8b6c2d316d5f1639f0962c036e7d}
\pessHexLine{2353b719bfb30fd3e6d80e42a24adcf9c79cff00504b030414000000080000002100306e390e5b040000e80b000020000000416e616c797369732f496e74656765725065726d75746174696f6e2e6c65616eb556dd8edc3414becf531c2ed026536fba3b42a85a764015dd4aa854aab4bdabb69167c69318123b633bd31d10121215dade22f173572e2a014f00d7f02679128eed2493994ed841888bd1c4f6f1}
\pessHexLine{77bef36f5e945219b82f68bed65cc79f08c352a61eb175c0fdd1636ab29c4fe307d4d0f82117f1d3aacc597c89674170f7f81d789a31d005cdf3e339d7868a1903c5e6d5cc7029800b30782e154f39ea205009a9e60c05f0a8ac0ccc24aef1c8301dc3f1dd40d082e99222c8938bcbcb96cf13a68aca500b19c8920968f62f8d42459562d0231eaca8e2749a33f852c019d42fbfff2a08e66c011a39a3e290e2}
\pessHexLine{2e5a0202ea6fbfb3e791176b97703609001615d287c987c01790a1003f77b608a01086de0916106804f5eb5f39c9ead7bf45c072cde0c4eb9bd2d9e77bb585daef6966207467115298808e0b5ac236786ce44531657374521a0448402a56001386a3d5fb4d79c1789a198d6abcc1c850c00479d7373f411fdcea9caebdadecda00c74f8d7187670d04f10884c75c7f6aae36faad69c98ae615fb1706223a80bf}
\pessHexLine{843e74dea1a023a4d620ed231e81ee687a6ede7662ef137791784db1ae8a041db84b938bcf1866e36ac85d0f2be1921593ad13f4e4229f090d3c42f7b0928d16230dcdf1c8e59d30036a9cd4808d137fb809887ad1da79852b764d67062e96155f392367b2d84d13a01b3eba2a6de9decaa8911bf2fba413d8f0b259f205fecfa4d0aef6a4c2d59fbf83e2c22809998bb19c1a8acab02c3449885ae4581a16a2}
\pessHexLine{75242b125ed094c56886bfe12ddc73ae2c4a9b2aa42f5109be8284f432318e518fa7f3dfd8e498b6fa68b022f5ba28b6cad2dec92826458697a0657b346932d779edfa83267df591e37c7580dd28fab6c161cf62aba5e5a3a8c008626052755fa510361211928aac5fbaf4689b71a2bbeeb9b786b3b2cb5a7ae7f47cfc5cb435dc35fa81cca95fbd81703c0ac559fdf24d74e7341a85d80ff98ca3fbdc56974f}
\pessHexLine{de6b052a7a2c8534520c62e28da6e9611ffbe18fa68f15cdadc4c7a643749e2f99d649c735b17ac270b7589b783accac8c9a2e43418a7c0dcf1adae4ad92ba824a63e851d3c6b10b2531806eac1dea50e7ce3073f3130fef8d0e716d2f12f5cd3790bb4d41dc225cfa59e691113be70bb3d38cf3c891ba650b75fcf5e36e13270dec6144c3b18bf6736478f34b4ba8db3b87d3f76f87e92e9e9c2fed0a96e838}
\pessHexLine{0708e1092ac1c782b8504aaabd08deae06a1a77c347604debb3712f82946e1c754a9f5031fed5831cde7156b9643c04b87d5a758df7c8dd30ab3a57ef5b3710e1d1e6cb91d6cef2eff71f8a18cb1325b26b880a296283e4535bde5d839a59baf3db9c99ecdf1ff58839b8e9b932c274b92e29f245986afa425c9ca23922d4896fa3eec2c73a5e375b515d47fbc1c52b9e0abc80e4f8c1b1ab1516f9f7268b47d}
\pessHexLine{ccb5cf8e306d7c437636c6d11eae1f257eb2f8b162a1328d3fb665ab60842d9bd992a5db52becfa390a5c22c11d1bc327a4f0a0a2c22106e4db4a86dec6cd97eed9c5b1fb806cfc47cf0d1fc37504b0304140000000800000021004ca915c0c20400000d0c00001f000000416e616c797369732f496e7465676572526164697573576f726b2e6c65616ead56cd8e1b4510becf5314b7b17776d6bb9190766190}
\pessHexLine{5836121c205182c421f28edad33deede8ca74d778fbdb6b881a2841342421c23210e2071e71edec44f4275f7fc591e2741e2b29eedaeaafeaaeaab1fb1584a65e0d392141b2d74fc4569d89ca9cf19a18528d97545e7cc04c24b7d490c2fc42cbe2186c45f11137fc6a5d42cbe96554975109c9d7e008f95a455c680ad98da40464a2a28310c14a1a2d2204a902583455518b12c44468c5831d0280732070233}
\pessHexLine{51ca852045a0e43a866b693818b1608076c07086fa0e1fac05355c5b1d61b43b550b4605bea48128064b596cbca5184ecf82922c985e12c4f5f8e1d3a78d974f1ca66fa47a1ec8252b61d8f9401b5565a642ab4fe41ad69c2916006492e5b9c8042b0d5cc1ee875ff02c174adbff1e2d8d90657d9849dd480494e5ded910fde28a692e0b0a39c98c545e66e47f60f7e267fb1cea7f0713483e81ddeb3fce2391}
\pessHexLine{776abb57bfd78a189812b4c4304d80159a4189318e1eec5effe9d4ef4eced1007e0214ccc052b1155c251ec7008cbb5632b362563cee393b0ef9e9dde82c44ab232789c0b2c84939f763a91e5a0c615e95905ae483a0c7590fb633d6411f45f5a3da9c5c5a2f0214958a2dfa414f57a4a8d86020691b4a07303ce6291df51d4b789c393e5bfd04661b54162592d9e59222e50c77f1dc3225ad5f1acb029e59e3}
\pessHexLine{5377aeab2c4339c19b683b0159161b2f15091eed5efc640bc73f945a8d5489393729fb36b21758182915ab14c5335660fc427beae4965223e2e970305c3dfc8fc1b059a623c074c1c52d1f738c08aa37080b96e20f84e1613ee27814172c368a94da83af7d451db396e8c5daca8c1ac76678610f3ab72cc0d415cddbdd79872bda2497637af2e0fd72a9f2e2208703f99b7e04c8d7390982a5122bdbd71ad48e}
\pessHexLine{fb1d278f443dbcb8c52ff4986300428eacbfbd1859bcbe73244e186cc5d4fd92630668bf529af35eb9b41e7282bd74669bb13daa4553776035e28bf8bc956239c2c6c26b7086dc7ede7ddcd9bf82377fb57011460d77dc96c95dfbb06f17ecde1a7bf93dac2278aba26b3fd8369ab72207d1b7ab1a1fe70e8de5488e8973b613e0be37b17bcc333477e902870ade73fe8e243bddd9066b4be394105b7ca14190}
\pessHexLine{4cdce59bbf41ade199d8463de25a6d5fa491e53e067c0ac4f838d7f9ea3a4184baee66da186cdd499aa04f209c6d3c8f46830690ccebe1e0237c274ba0d2a29ca3dd23adc7bd8a6cec95c930f7428a1f47faa0bbb3c087cadc3d937152ced97bd2fb6032746c6ff55cc76908f35f91d7f67ad542f7e70a24903a2197651ea12fd37d5630a2b0dcaff6caafc9a44f929388dcdf7e972b7c37771dba966f8d1273}
\pessHexLine{d3e71a82aa91d67cc3fb8e52b0fbf1b7fabae1458f504728e51d3da015ec61e6bc6156df3b5c0e1ab5a95de14ee1ba1205b5ecb20b17dda06cd6ebb1284c65352b9c0079eedc83856dd71c08a5c2161fee6f6ba928e056a5883dd0317c8dc67271cf28f85cda8daed9e6eabe5d619e0892add486e056458a42aeed1c742b9c5d9d54e536a7bd45e99f5fdd8f9b4fb60b6d7bbbcd30716c5308b7352771c3bb81}
\pessHexLine{49b4f5db063ff9b03789f0b9aea37763c7a2c06e7a9e3461dc6fc08be1e66b73eeb381fa516f5cf8a4f452c2fb09e9636986e201948be47c32e627971e48ef99769676838b61dc8f2cc1ff02504b030414000000080000002100aa314b9d850600007c14000022000000416e616c797369732f496e7465676572536d616c6c4c696674576f726b2e6c65616ebd58cd8e1b4510befb298adb4c3c99acad9c9235}
\pessHexLine{5280448a4842c42271885656dbd363f7baa76776ba677f1222718028dc1012e2980b129017e00e6fe227a1aabb673cf68c37b004b4d2da5d5d555dbf5f755b64455e1ab8a798bcd442c70f95e10b5e7eca2f07c26d3d666629c52cfe8419163f12dac40f84fa9ca9051f0c6eddfc003e964c6b316712a4480de42930c838d355c913284a9e8a0b28982863f862c9a1e4a62a15ee48d4a4619e2bc38402b3e483}
\pessHexLine{bc140b817620312f13fc66b806a6129833053312650924a2e473232f81691282736114d73a869bb7068a655c176ccee1e9fda3a3da95a38c49f9084dfb322f5783bce00afc0e11ebef47a6ace6681a3a95f0143497780c9af942c21d587ff3e34b08347e43d741c2fad50ff0519ecbd051343710d81d244c3c25ae94388b53210d2f21482b0502261f820611ba23ce995c1d5559fb04b67502d2c27da7521e9a}
\pessHexLine{333d33fcf9137d0c00be8267c7745870108d42bb1677ee088d245c0048b4b7e4a8008dadad606499b6db4120525a517c156e08e0527338088724148f22fb311ede46478a529c619e88352f7966d54dcf98acf875fc0a84def10d7d75366ddb19c6a30932c7192b5ab1dd6376186b14445f6797a84ba804132d7294d1543d4b1b1f252469285369975896a40939c4d2660d7b019e791b22b13c1e0cb63c9ee768}
\pessHexLine{f27febf07872fb067a2cb95a98e570f41efcc915b651cba9c836b73b604a12d11366e2ac92535dcde72d975d534ff5358bb7eb5f604f4e3dac501430bfae8a182aa97b51878dd7e5b9b3dcd5da31525c8a6adec8d223df8a68e9d47562b47ef5bd3d2c4f1fa8293f9d620539bf898788c7ae3b598140913c667a453eaeae0481a0f4c4d59e1e0de47045999d0ca8bb769dad4102936ceb1925e239d3e65e92c0}
\pessHexLine{2a84e1b023b36a64ca960c022689c8709329e7c5a621afe3874b572b1e9a4e35b98bede4241704e75b59da2cca4dcaf885819326511b7d91d31035a9f349cb7846d9f1f9900ec013eddc5057965dc1cbcc936de8ed16ad14d92673443ef8acb04d63f383c9715ee24ce985db60934b548138db5e871e785d7e095cf5c52eb476925e735e6e739abd9c3c2b8c6526b89b3689c2664e19e29ce7c2612a357165cc}
\pessHexLine{cc97607df5a060612157dc0e06ab2db2ff43bfa7f38cc3493d23c0a2e905f6a1be8c470e53bb52e030d6b31eb65837a89cf0b9483842dde4240ca32ef9f024dc52d6277ad82f3a71a241b05d9e3608f1c8b506d542d4def7418ac79bfd3042f3c743347f3c1c8d6fd89a198e0efca0a6cbcb51c1e7db0dd40b77bda5d52aabd64da1eeac36d5e30496530fd5565737adada4fa56d4b07efdadef2a3c1817ee0e}
\pessHexLine{d0241887ff3c3f43f460b844dbba631c0333d5d6e527ad564bbdcb4fd0e5b74d3fc9ed11f66433c2a41bd0690b2d90547f777b0e1e081cee7a64e8b47f6d5403016d3cfbc740f0f6df0041fbfa54497b81da0013b3b5e4924351ad799f135b5344cc31ecc14be3ce77eae311fe35a17b8e8bba6031a9bf6c98c66da6f186a946ded6b46fac8d36433caab31db5c705cd549c427805efaf3697acdaad06bd8f07}
\pessHexLine{5d2c59b2338efc6a213906b5f1750f444c5e9cbcec56455bbfd738e329d6c53b3412724c7c493d14391af50ed5ad6035cef97ef10c8514060eef521bd18b638a17cd53bbf3c7efbd1a89dcc878061b8cc879d05be2f58df2ff1e75be73f71535de4361fdddcf303ea851727c759935d7e3addb653dde2840582a0b464fc99bf0b87e366608d41a2a9c06eebdd77a12da6720bef79ea2599561e4195a8975a0ab}
\pessHexLine{02a3cc9301be0c1d737949b7637e81803f93fe2dc91c93b3f37c29b024cf4b61301ff6399957a6a88c7d4deafa45080fb342f28c2b771a65a5ce898b16f6cf532c95ee63d0e7e22a92eac03d5d28ce97bca4915e5674d2fdd30a9f92e47023436a82dde4ed233a2bffce150639d9a2e49c207dfdfa6b9f7b30d106c86a67af06b0802cafa5c3fd4086d4fbd98c2709250041ad5f780fc0b58551f01cdff71dbb}
\pessHexLine{777435d5abb072dd78179dec5e6bc8bbced929956007f6b7335b9bf5ae31e253d2cb3ead9f499d68b614d8c8f48b5b9cd93dd25d7b6c83f14eb9bf48df5ba1fbfe59a0c29dc0a51868fa3da8b7faf7059bd09f1ca4bb5090d6c543d542aadac189eaed71ef76d893278cda22a655e0b84ba65c4ac2fe0c594844749bd9dfb7d66f7e65d16cfde637a7c7f3775435f7063be0f8293d3d7679da864e762d6f316e}
\pessHexLine{15436be8b9df041c5c338fd79b1b997d10f3d363045f92bba792582853e65823b3be4a5ac496d4efc9006f1357fc16f717504b0304140000000800000021001c3551a0a80b00003a2000001e000000416e616c797369732f496e7465676572536d616c6c506c616e2e6c65616ebd59dd8eec4611be9fa7682e503c67bccece464a607707b49c1c48744272e044e422da583de39eb577ecb6c7edd99f93202111}
\pessHexLine{a2842b84045c264291008907e01ade649f84afaabbfd333bfb03485cecacdd5d5d5d555df555553b2baab26ec48996f9b5c94cf4ae6ed499aadf5132c933ad5e36f566d16c6a35ca7613be2c649ebf54b95a3459a9cdbd64ef65cbe6a3b25e8d46afef7d473c2d8b6ad328d1a44a189ade4b32d348bd5062a56aad72217522b2c6080909642e12b52813558b655d16bc2ad360108d3ec463a9f36b6194ac17a9}
\pessHexLine{c2825a89655933d132ab4d23926b99640b61163257ccb79bca74a2ae846c1a99e94c9f8d68e62233d91c9405868a4d2116b2aeaf23f1beca305bbb8d44a30c49a7c546af7479a9c5a2cc73ac2c7524f65e1f6959285349e8f3e2d9cb97034bbcc8a51e9595d29008ff12f1a3ecec834ad5b2296b63273cb93f003f4046f4cfcfd5b57f7ca1ea62d3483a04f194a47d5b2db345d68c46a6e5f0dc9af5d35c6871}
\pessHexLine{286e3effc32f4530c7d38f332d7271f3c5ef696c2c02e9c674377609b5d54888b55d88a7aa3459935d280cec1faf31b0a4a33a14ebe3834f72bce690f385cc6acbcba84604bccf98993e30a4c7e25f7fda1a01cf0b99670949f0e5af84114d28cccd57df34bc1a531b25e618feae58cffc5b436f348fc54204ad4c583c8ea658bc357400d67f71bce42dfad91d1307e05e48b37a0af78474bb5c3e7ab7a87255}
\pessHexLine{28ed8ec833c04aa8b8a95ab3f25b9c131f3b71f3d5b762baff444fa66f8d46559d5d48c44ca2962e2aba335db5672a779c694a833f2d75d9941a2a60e4d2d2b734d644298722a6bef72468e3518a894078e46ffb8100670ca710ab31cb476f6e792eeb33121e43e2584cdf7c1c17bf9aec10346583689787379f7f3b9e54b26e32997fa4b2b3b421dac9147c83039efd247f72f0096438e4e5ce14381e060611}
\pessHexLine{ac0e679894e212143331bf26af843f317f43433b4fea52e6ab978879f0596eb488c5ec070221a460b2f72079b4ccf4cfa58692ac3331accacb6d6e1d22461673f645eea91189a0b652440713ac8e16a569266f81209588a8c660fb434f319d3983b44ac04b00b3d282dec7962cdca98b61315412da5082ec79a3ea98d489cb655ca862c74cc85b081b0621b33f151b036cdc6d3028b4ccae62b3cb665e2555d7}
\pessHexLine{65dd1e2e94b2a73bdd23edf1a7ea19a0523f63b2bea6f5253404ebf03eebc6cce1f448d4cbdcef08a99ec2aad8930ceea2289f4cdfd832a3b32288426749300beff48c988e2a6447c8953e6bd2d8fbc3fd12d2b253deb42cd499c453b614f31a7190de6b1638fb3e252bcd6b59b394c1a1b3d6f13ea9642d7cf3c77f38ae4c4ffeb6ee79db7432edf121305f63038ad5ce2802e96c59e6497f8b069bbac9848d}
\pessHexLine{f6f19aacedce068fea0a70141765122f248c1e981431318ce441dc62336b081bf9e44180a59bafffba0ec5fbb289cc66b1c0a91a1187e93a64a702d4925b05e72548211da0fa37a17b69e8653c0e7f187be7dd7980d91084a5d000c3908ede8b73f3f5df9841a69bbae42d53a893163dabcd4570712ba90161dab4710145d703832e52068c3ec1d681748e7eeaded9a26c8bbc89d91c08580049e00216a478a5}
\pessHexLine{a8a309b39963909ea09256673d329ed8e8ec425c00c2a0281da0435cda94b6a083536bde012a4145330e778e37e353f6066b102b234e2dc9964b1408da9a2bc6a9b97da4f8d81e1109ea51242dac99556ed4965bfff3ef8f736cbb8252de3e8cb91a587b7e8d68c3f9c9ef88f4951b2be754de113e1029a906b55ea9bab456e5c78edabaf820f558b5aba33b82e3a80d6b1b74c8708dba2729f8c212096d18a8}
\pessHexLine{bc30624f899a1282b6d3e7ddb46cdea5a275d4d30c87009ebf60c8e6ba962960e78785886d96205960d29e79b1a3383f5e714dc4153048cec58caae2a7ee75c587d0337ed2c3d4f390c53ded797827da6d3f0704c04d2ab51081dfc1beda6d5080f5644b6957af000b1727b6e24580a1d8b924c15c31e38a92a0c51c1c64c78a50c6ba910bda41765d5b1d426fdcd687d3be380c7a80f135c3db5d261a18c731}
\pessHexLine{66bf22116e7efbe7be1331db77e6b4309073031f8db0941fed51043f3b9cb5704ae5dce10c754e7a1e4dc7de5264700c1c84375ffc8e45e4cdde99f736003fdac2810571efe10a4d06e572493807a33922829296bd851fa2b0bcb164d443bccf7a61f21927e15e35d8a767699e6d694bb3b6bade9d939ef5fc21e133dcdaa1d38ce4f4c8682b14ae51682f371c8f7bdc9a96dbb060ed19fcd2a2ce7fc51fe0ef}
\pessHexLine{eb3b488904fcc4bbdec379d4910ff327e143965cb9ba9f0503209c87e40e3ea5b560bd468563c2c7fbf941340d6bf4de178a4a336ce3736c4f51370fe0ad6bc2120ac0358b1490074640636dd80723735d146352fe3f4bd58181bec4714c097b628190ebe683b0451f67df42498386377904f611871685b701cc46e851571af49a696ae1c5a7fa56d3d56b9a83139efdb66b9f8bb6cf43f188e7022e4695dd25}
\pessHexLine{e718e358149e05663655a5b870769e571ca3a73ac1c40abdffa1ef79fc7a396c112bc878022fbada6af5d0c0c2499cec784bb282f6ce27ab996efbc07ebf18f80daed0888f5da366bd72303599a2fbf72cf292dbc8361e07946ddf086659bf5fdc4dee7b3cb6fa905170e70a9796a8046a84f68d415adca159ce4bc8a933a4b9343b27c7861d6c10e26022f2df932481ed32967f38766e6fa6b0b06d7baad7ba}
\pessHexLine{86b6b753004b8fc7b7cb621edf8d049cb11871ab3c6b6266499d4a2c93c4e690d75c7ff99c180c2e07863a42ffc06c9668d9f8dd9e153624e6481496bfb7a92fed455e8e1f419566632b480b36795b5a873d29c2340b6d978ef29206f8260125de738eb2be0fbb9bbb2e9682ce6fe3943dec840fc31b518f9db71fce2048706f577e024789b82689ce54f3b6d8eff646cf55d6aa70fbc7f372a313b35b0c5741}
\pessHexLine{1c9f9033df21510bd35c803aa5b0bd708d1a0101175adb8b731eedde38484e06171a8ae3fbcb5f5389482285b7989cbb8ca0c3d4a603f6cedcde5b0c6b2f2e2b7b186845bdbfb9750524ab137e50d114db3326cca642cf95037e276cd2ea1bdbdf51bf096c25024abf46eaa521644577d7135ebf82b20386dfecbbd0b1cd5b7a653bd4f48ae3842a7c0e1470ea0aadae7aa664e9ca656e0faee0db869a1fdf7b}
\pessHexLine{69d725e8575e84b95a96f632a72f30c96b21e31c87d5937090b39d45dac8efd18d8fe3912fde58749280ac68851ebdbeb727e8cedb9475831c67af5fda4bed42e2e4967c6f7e99355a19a38c98cbc50a78ddbb350787cc8cd027d98c86820a7906ea2011f085bc44b26d2e4b0199324483698f1c6e2114523da06063efb9294a0bb9520f65c30ae89819d5553e836c919a5777a48bc0298a12b4cd1b7a9010e4}
\pessHexLine{ae24305836bc01e4b27a179d9be7f06a39cedbccd165bdb9957d47c330b7d74871a62f649d49ddf84acaa9df329316337addd3aedb9df9f1fea0bfb2b7695d5699dfce22fa9e0cb2ab94bed576d8e6eae19e60fea89e204defe808e69fe12c4f7a24b498b6e36043e9a9faebbd8c3b31d4b4319976531eb399423a225acef5b1de6baf0a51fef8eac799ceb2a26b700bcc1845bf77e42fbf56a74703792a22f0}
\pessHexLine{c556e74eb6c822ee010ad9aca6968492dc879b8a1a1c5782c4b44070532ab8d8e6df8301205651115674e1885fe7b778e2da10ff510a466bf7df7f9671aff451c6d6d9fd2b348603048da5d9faca11de377bd0ddb1edbe0be6cf50287c786dfb5124b02a3b4d9d6cfc7da3ff0c1fb300dfddbe417db51ee0748a1ca61c50dbb5f6ab509fbaad3e4869c5659cb65a232ccf09c82ee82cd438b483f6622e8ac6ae}
\pessHexLine{4f0952e59fb6e6b979e11a8550982f98e5b2a14f82508da29c6078c15f36e98da0d4e348247ea2347de2f31316b847f63c059a7a89d4652850ea3338102532c093bd653eb2a86ccb367f7904e24a4275061e5807242377a5dca492ea02b5c06118f069811a9b56b25674580fe1750feefe57a89ef5038573856477e790bcbf447b18d951c2711fc8c2f5dc69f2c613c4cde4cdd1c8d7723de5e92af5ffa7bf15}
\pessHexLine{ad677aafbefd30f1fd277a72f0568bf38c3e5cc607035b8d07a1e2098b5d84397f30187edff09b3fee43852b3614fc79f7e7eb7f03504b0304140000000800000021002c2289d8d00600007913000024000000416e616c797369732f496e7465676572536d616c6c53656c656374696f6e732e6c65616ead584b6fdb4610beeb574c4f216d9ab18d20681ca98191a6400f7d002ed043a01014b51457e2cb24f5}
\pessHexLine{2a7a08da22486f45819e7309d014e8bdf7fc14fd92cecceef221ca8e8b140902697767e69be7378a4cf2aca8e032f5e36d294bf7a95f14dbcf452803590d06f74f3e81a7d932adc41462990abf8032f0d312b214aa4840b5ce60254b398905e47ee127a21205de867c5b267e1c9f4c6559f969200612d5cc440185982e834a66a90bdf49518254ba1299ca6499404008602144cec76833c6571594cb30941b7c}
\pessHexLine{3d151b174eee0f523457e67e20e0db675757ee974afd1519bd12b16013e520cb450a1dafcaaa40fbcb42c055e023f075240a3100c8b335a2bb80dd2f6ff15b280b347a01dfe4a4070fffc0c320e333fa32988a9082810aac4b2565ab2bd8bdfa5da946891fe114469fc1eecdbb334786f0e9d1e5eed7b767e4590a659608bc16712920cd52e13cd8bdf98b65e4f1194ae14780585490c3c548dbba04591fafe8}
\pessHexLine{f8fc287719391fa39d9593bb0cdecd8a67a4da0a97297884a206b06a01b0d098dd80b0519cdc3c7e486006f82e2b44a2ac7b2a448dbf96542e93e7560dd0568046e72f24219c6c111aa64d251d24ac6515b19b3f8822235c4518f3f7721904782f233a2c6592c37356eac8c841951edd3bc932f6822c49c6fbe038391fc646cf460f8fe4f1838f0597a5f1b641387e0c18ce993f18e4855cf99500032fcd2aaf}
\pessHexLine{107e1061171dc2674504f1fc828e5fc821a6681f33e77344e9b91be676ecca285bc3fbbf4de54db67cebc3b294e98cb1c5c24df202a271cf4faea9c85f09883895166541d58157c85954ed7e7a0916aa9c8a404e05a13e6337d0d4393af6b55fb9f85ca9b46db72a7078787105116bee45b15565185134eaa8f6d3a5ec5104c62c2a367e5081ac8427ae1514c6a15c532a77af7e3345736f7cc05d7bbf804a9e}
\pessHexLine{1a37a74885b04e142689a1f413a5fa8a9c0f314df88052b07bfd33cc953ea7ab690e619125d4bbd289b0eb6cfb4e59de0f21394b5763f04d8055ea42b47a0b18f20b100ef4f19c3a7be5c2f0f8f12962641b50ebf67084dfc34963ed0bd90d549de8c821214c1d01f6b2908a8add8ac21baa70b2f502bf44bac8e2693f17fce4fd3f87fa9204f6ca88f23336221ca3dca7c13eeab42a2614acb82274743c13a4}
\pessHexLine{c9d63edf5abaa4edc6ca0528d6f05c576e2cc27ee1f6aa36b28da89fe7f822c8d2597159cc78801b40db24e93caaeb8fecc83004cfa6ba3718900c719a608e2387f8610e11fe95154d0f8ab0859f55bbc213cf56bcd4f4dded63c0e6cf3c0cb1c71abafd4a337c4db804627385278674577ebc14f537bffa92c85e136e9f7dcdc660ad5bc4ab27bef9aa6d7698f8d4a13fe7b791ad51bd6ed1ad02f296aed7fb}
\pessHexLine{2cbc39411636eed457135155b4528c408e4eb1e7dec16a98bbeca461eb96d8f1c62186d6424cd02bc5cb5ac6d139d87b24cd231d2f0734833fea30b87649d3642f64d6a245978dfb0b4d988f8e16c7e707c6d2e20384b9d084396d358cd68e84c99dd062ce7dace5c1ecde0cb58ee508b7d14afaf1f782a9012fef865dcd28add3e92819f79deafbc49b4a5bcaf942a6a5a85cf4c4c36e9a29321cf797847acf}
\pessHexLine{bdcd5f2ba28fa7c385e11eaab2a25bb00bbe284c350c1758787feaad7add9c8f0a55547cbb7bfd12e6c38503f5214e782332a727baf4acfab0914798b556949bdb770bb54af9c159df144b77f4b3e80535533def97130c99d4e814dd6143d6d8b1e5f95f46a4b3cb77fddcee4d759350b4c0cce4e018135e867b094e6efa3cee4dd27a003ad1ca79e23543137ff920701ab16da034e8e62383cd84a3614a5253}
\pessHexLine{b35436a97cfca1443bc274e30451568ad4c11aca0a34c3132652133fcf4a662ccda7f48fe1ac433dd8a2a456d399e320a292c53d28ac279889ac1cb65a0f371f550ced81d4bdd705620f69dc52cd79da469d5d0457642bd1ca9e84211cb0a205bb748fdb1e6f36b5ec081b49f27a70b23f0ca45a70705039daa893159cd45e76f7f2cb59c252902bd4d7c9f1812cb77c13d79c6c59df18f0cfc5f5b87da84a58}
\pessHexLine{edda945dd4d790a9ed9ed56f0d155345281f70d3d68cad285d509719d906e8ff1236ee0813bbd0a70d47b7067fb9357aba783f3278dcf8f3c74d14701f319b5a0535b4faa7ef7483f1695b44257a99e9c5f90011e99f06ff653677a9892b7784474f75a417102deac9da7d6b4674b3b41b39afcc45a085b11aea49db8c8749b64ca70e6eb052acc4d489b3b51e1035c128e98e10fe9d3bd1dc11d7f8d899e02b}
\pessHexLine{2d74c8eec00c5abce442451b9c39559e7c976c191a99f38021999b2967f32eb1e9cec5a690508383c9f6d34ad2d28bfb696bd7d53f417a81d09d31650ff53ecb78aec94e2dce6ede14ed81e939f6d8836bf7cc76cfc1ba76cf1bf52e61c20a1298b6dbfe5fea5f504b03041400000008000000210083c8c6e683060000d11200001e000000416e616c797369732f496e74656765725374727563747572652e6c}
\pessHexLine{65616ea558cd6e1b3710beeb292637ad2d2b898f42dca245d32640e318756eaebda0569496c92eb925b9729da6b722487b6a0bb4d700450ecd0314e8eb544fd21992bbcb9556468a1e6cadb8f3c7996fbe2125ca4a690b4f98cd0b319f3ed50baea78fa5e57acd8ae9e7421a6ee96324fa829f142b3ed76cfaa9583dadb8665669739bdc5742aea65f70559ed7e5b6cc67ccb2c6d599bae61a1fb6659eb1cc8a}
\pessHexLine{6c7aaa7479ba6b21bc3d534658b116f6669f406df23dafbe14926961f3d1e8eed11d38e54c1fcd69e9068cd575666bcd61a934d89c036ad4ac80a590c272c068412d4160d2565c83a9e7b462ead24ce1e8ee48b2929b8a651cce1e9e9fbbdca2d8796374345215976032fc58409cced1688d11b179c1e13b0933d8fcf0dbf7a3d1822f014b537318335cc4b48184cdeb5fe9750263e3d72882b17b97245e1566}
\pessHexLine{27b079f30b08fcff06cc0418086fcdd4954bc8903d540a85a9a5584f45c956e8d8fb6789d7b7ca6232f6683b979133fc1399d8ebecf84ac211ee2284c49269c6f4c2abe6aae0669fe23884a999a4087d4cecf07e025fc3a035b55cba240d2551346b3e77ef9c03dcc20c9f138cef18ae506846c26157c25826b3e19ab426422e5e05d768f055a840c5e443ad115db7ea37bbf2611cc27d0ae54a8e468849a579}
\pessHexLine{d96c34a55da6c5be68b6b30b9b1fdfb9c4a38bf9cd08807f8b006f33ea8cb9c2a3c9646a31c3588539f6053652b2eb5cc8341461d07beb1c363fbd86bd556b62c1aed20ad690aff18b9a5b86f6366fff349374a297c5e6edfb08a2252f7da0d3b2f20aacaa8a9bf8b57384af75bbcd5366a7854d4d9d65a95abaac0579ec60fc9ad207bef06d4d4f5249c95791987b41fd0126e93213a5c62137e5df0ca70443}
\pessHexLine{01187b7487da62ad9b4669abdd8184b5d9c9d99a431ea5c015cb2cc47299b2c5c203818849ef6f90240604dad4d77011649d26c69d6ab1ca2da5ad95edcacc9249cfbb5bbd046621476b59ee84c2ee701b3be83b0904c21ca2835a2d97aa58b46cd1ee3dc44745cb98a1b2cdbb901ad8b3e412e52ae4fa94840838255f3162f62378b8e6c8e9cc12929070b1ba30e785ba06f6cf5f7f406d304c251134959b25}
\pessHexLine{0ab18efc2f328b4b738e038083988e9ee110c8542d2d0803737c58a0292c3c0d87655d14a8edc7180d069b2bc33b7b6e28b44d53b2a2481d9f0e53db38a7c5274a2aab246dadcf4e1e3b5bb54562c1aa6edebc87e14e0fd4d5a2a8c0382903118d3e160a8d4c9b6d3450a374cf60d75bdf99eb6c34b83d2e5a875b6d1d37765ed8496e06fa9aa0d8f6f57fa402e354348209533820a1bd9de84db371f7f2e3c6}
\pessHexLine{4114fa73c89fbbaf3b1483a90b0403b8db345328cfee3854872c3e8a0235782e2a78e019182f672754e2652de105a470f291e3a7975cabc0e72fb0b2c173a0691240749009e2af8eb863be03cc2b753ac1296f48fc11b57bc68acc994b1d3ac603750be0d96219f4e7961113913ea90f49370324889ee09f4383e34ab84035c7225e185378d9b1a71f97e46fff09e043daa41bbb7ea73dc6ed312a23dd46ae61}
\pessHexLine{a7fd35bbb5587135dc8c1049af9b3aab8eb5c334f15f0abeb45bec0c7d224f4bdc328ae444605b01139d62821df725c9ff9a169e51f6ce8901de6f803e6469f748e6e26e66c4ad38f37b90517dbad1d263b61c36bfffed0a425b4323f881018d7b8c8bcdc0a282e42f29e0f6a0b78b92c36df6f44d885558b851839175c3cbe3ad9b3edd41890e147b4f9fb3e69c18e1f56470fabbd671c3eac2cbb683985c60}
\pessHexLine{be523a976a319f74ea130f8f094423b4bceccae95409a734f6e939d48d402e08e2e363978a2b2ca3bcec816a85b73ba752d6452306940f8997b65462ab046c44d3f80993b5c9b4a86c7bcd42ec16bc2cd904aef13aa66aca4025d0b8a45240a555290cef4f5184124724b717b50fa3084f0bedd99df9f1080730963e787cda3a871d4675a09bc0505928939bd73fb7a7be364bc6f26aeb7211df05bcfb833ee2}
\pessHexLine{8e621874f3d367ddad6cd3a3c7743421d8dce0db66cc358c30691efc5cdbe186eef48b3d333b896e8149830647796e53ae852238ee8361b48e73d1d8fec9918cbb157b5371bf84137be2b6220da28a30891f93a8852eb74f8ca19a74ac696ff40d4e2a6e4c7aeb5d6d608ee415aec49cfa802e4b7bd033c6fa79f0d025e660e718df1b339cae431180c8c0bded223b0eddb9f83de82e6c3b145439e5908ff8e4}
\pessHexLine{dc745eb01c8e7cede584f560b0d35384ab5682930855042f4378b2edae45e109d7c2541adfebc8f4f84052c055fb334d025428d9540a2e76541a4cf7d42e475c2ef6fc9cf22f504b0304140000000800000021008df084a1e20700005618000022000000416e616c797369732f496e746567657256697369626c6546616d696c792e6c65616ecd58516fe4b6117edf5f317d937cb29c18411e36b72d72071b3d}
\pessHexLine{b4680fbd242f075be04ad48aad442924b5f62209d05c0ec1e53145f39c3e1cd0f6d7f43fec2fe90c296aa55d79ed003550f8702b91c3e1cc37331f871255532b039f4a566eb4d0f10b69f88aabdf72969542f2e7b5e233715ce6599badb899cdce4e7f059f151c4aa656fc3413da309972582afc29602db4301a6ac9ede3b2e4d0944c8290c02017b73c835a655cc570c1d262963299898c190e692d0d135283}
\pessHexLine{41dd2c352d2b41d652f2153362cde1868b55819a7101d81d94580934f554c88cdf42c6d39ad4cec834dda629d73a6f4b306c05ac6938536454b92143688746d5750ef88f5e322ed1ea0dac5a865e18ce63383d9b495671dd30f4ede5c5ab571e8e2f9c5797ac12e56636ab1b2e610fa95746b5e880e23001334cc33ad473b0fe2557556b1087ba97f91ddf00a973767c2e455eab0a9e33a5363698569f4ef127}
\pessHexLine{836762f5c7862b666aa567b38ce72e4af09584396cdffef40dfe040dfef7922215989b1a6418c2f6fbbfc1ef31bc107c862036e10ce06b8811d41216bf86d74178e5467453a232014b1cc61180201668a4c2e0c01c35938e3817f24f4cae386a8e2bd60c6c7f5e4b6d1d46ef62dc294ec989105794a804f21603e63503c559641c823bd663b8bf60a5c8bc17d62c13ce6618665c5139cf930a9f76de4ff81e18}
\pessHexLine{1c726ec3dc6e6d60fbee5d075c83d8fcbd1bc11d350ecc17b0dca060ca34a7f71b610a0b8fc74b6379c16bbb3ea2350ebc03ecdc7a034f3f395c12ddedf4b1390bc8d53e0425972b531c470183d7391cc69dfcf687f7209f7cf88bfcbdc3552c4bac47971e4e7be2628eb6411c87b1c162d4569494cd66baaf8be73d6d049dfd21dc141cf31ea07203f8e428035f2fb1e82b9bcf6ec291859bd01c13dc0ab88c}
\pessHexLine{1f0e494c9c4689356dc4964bc5d748533ccf87a8b14ebff4fac37bf2c995c8da66e91c0ce6904ba19030d5622579667922f08c1768a4652c6316524237981c76f1ce34aa682ed347b30ae74a842425039dff6c6006e6408cbb23a02e6010e4a5682ebe6c05a2153b2742473b3bb67f24530789211f60f8f6e77fa571262aa2ff5a46966b04256fe00d0711c692994f97dacd6a9af547cfab7649a932d0094140}
\pessHexLine{81188c84b1de5415e870fbf3bf7711f3a5f817be49742172f33f00c466fa108de016075ec8a625c2329ec72601294c0f6a8b99b78b939f0e3d1e03fff0ed369c6fdfbe0f61d1b133fad333ef91fcbd8527c89d3f828840e4b0c3fae907848c84d321fec04bcde1839e71ee76202dec09e3bd3816cdd065e96eefc02731fae49c5a24a852ddc06b1274518ad2b8515c73b5e67a40a83d5c498942fa3162b91fbb}
\pessHexLine{8300d9f9edbbbf62869a08f4f6877f18bba5c3a277532ff606ac54173dac05478cb4bc7fa163ee9f9d1e463879a170713868c2519cf83003f1ecf86e44af937956590dc32c23c2b6a709f56ff882cd85aad1cf160aec320be27c77948cebb20b469fab01f7a5d83fb6a1cb92a2a034216ddd0c36307fe6a9ed3b8b22a4a0148c9e35d9b62bda09ddbd687b8f681b1e646c829303553e0d81e1427d5cba1d4bb7}
\pessHexLine{5deaf2d82293904c621fa3825ff50aa745ae7a15fc161b71605996284a9624a54ebfc4f4d40e25c7f7451b4ed54253376de97ad6c72808d262360da776117977c7738bf3ebe9c4ea33939289c1eb5ee80a5a2de46aa431c1fbc84a8de96ed24d7e4b578dc7ab79531b565eb84d8287f1eb8e8f478bef25f7708263a788e6feca4ea7cb9816ba7220acde93c4ee1808c67c1e4e9c0a778af843c2579fa818160a}
\pessHexLine{19607d4fec7b52e718d50a6f5214ec209f2f1e08a78bcf6abe20aed8d813658f4537b6f850c97fbe9f2f38fdbe75d2ebce535cb37e625d0f3ba0e2568ab5d5cc076c63e928c1bf827f498b0e6a0fc7439b077bbc1276e5dc29770ed316e4b56e95df00f9a27fb1856e253d6ed8cd9b170fc36e8cc02fc5081ba37d907e728b3aa97d902e5be92e343d5609b55b1e2e8716de8de33aff0333094ac5786258b09c}
\pessHexLine{0c4eabbc9c84096f478444ef7ccf7c767a48753b91d9d9e9295cacb9da749d1f7d68f0df16ec070f8dd7ef82676dc933cc6f99966d46d8b5b2e065439f266ac9b5fdd040ad716eaf6ef7d0c8bcbb8f0fbadc417f6e2fa1dd4717cb356c06830b1c3386a585bd7cfb3bf57e79c7e80ab6b0bb3b7237161296067b9fbae1ca6c063ce8cc9eb84c4e5a1f745eb23baf931d353b39cfcba30b6b30f2f0d014ddf07b}
\pessHexLine{6f42e9f8a68023050da548bebd851dfd2293f546521ff47fd562d54bfa6446d718ccbe288930c1f19a41d3f6528d114c30dc14bc22ed1b1343f38318ef014a89bc8b393efba8f75581dbf5449c78714bc7fd550a8315ed77c563617b1dda0b1d7d86bbff6aa8ea4a683a7eece106ecc9874fcfaf654740f6a324655a707ebdb45fd69ed1c74239a7c5965aaecf4f501c9e42ffe5729af9afcf7d0a6cdf7d374a}
\pessHexLine{8dc856db25c13871be8e19114d3abfa6d3f0fadca6d1c71fe1fec1f909a65367c9c925057f5ff864cffec9f51fb9f5387598104d54349811eecf4485c19f62fbe65bfaef4d9724162c3a586a295282123cb8fbbb3b51aa4f6cad914d8e310e4d1019cee1ab16cecea045e83a12fac69ef898add1986328d75497143e4df9a8fdf06dd6a0997062d5586cd0740e4415cf0536f774dd3fe867a2bd5251be9cfa71}
\pessHexLine{479c74cc740516fd267196fa86fcae56b44b381b39d79863041ebeeee458168f94bee98eb582474575e577f2337dd92e37ee39a96a6c70f12cb362d1e4f01b5ba15c6647be7eff17504b030414000000080000002100a2878621d90300004f09000022000000416e616c797369732f496e746567657256697369626c655769647468732e6c65616ead564b8fdc4410befb5714377be338da3daeb24851c80a04}
\pessHexLine{422b269043b4b1daed1abb06bbdbea6ecf64401c0851b4dc0089732e1ce06fcd2fa1ba6dcf635f01297b194fbdbabe877b96da4e1b074f9468d6966cf6857258a1f98e2c150d9e8b969a754443d1c5b3d92c7baa0d7e8356f746e20b2a5d6da3e8d1c34fe0798db0f2df41cf019768d6e0d03a2ce17b5c0359905a39a39b862305e7b85c1baa880f861552553b9b46a464d397a42a104d034e541656b5b60825}
\pessHexLine{2a4b2ecc715a836d7d7eae4d98637b29d15ae0e3a8150e3378f82852a245db0989c3da87b8c6c575870ac6cccc995ebadee014b840d3f64e38d2db9a2f19c9f8f8398ab22185dbb6836153d69305b7510a3e333c7eab8881b421726174c9e39e29a93d0b51d4195a32220f93d32d0cbce7526bc3053ef3a38253d8bcfdf327880b7e3a27050a36effef0b104e28e63178d5010bb95069570c871e8b9a8a04b22}
\pessHexLine{e0bfb8f601b7b9ba0a7c775cb11807c5962a8565405140070e6a976425b55e0dad12380d133657bf00a577540fdac202ce422d9f370fb03f432b0d7581de7137ee8ae7bd821cce3e85af85cb1accbdb6709cf871db5904a767b079ff779e9a79b379ff4f144df448a14a2a99967c2cdd63477c7476b6a781d8c26d27526ecd6ec9d8fcfa171bd9b1f7850753acb9a741c70cf0b7f1756042f9ade3d74524a038}
\pessHexLine{af0b27f858064e694d8cdbd7de34c4443d2cb847d6425508f1fdda2419773e29ecfe5adc6c56f0b2a674f3eeb710cb492d8521a11c884b4e5bbe160468c56e7e3973a2a086dfd073de87d064857e3deb844a99d7d44b69908d8db3be48b5c2bced9b34ccbc84de7aa37bc66ede2cd9609549ccdb6cc2166113047f00ed8c70d8f80117488e3dddaac507c4b50f49167d98c30a0c9a4ed2cba0337fdc2be84e30}
\pessHexLine{f64e3ab9d5a7bf22ebb216dbbc155dd676504b2ec7d742ba9b16160c94fbb325cfce59d4eb18f992531f03e1e4dbb09b9e9fab2dbc24b37d1b10c6eac17172741da7f749e8e2b2dc777a7748d1c8f176f81d16e975ae7c34dfb199ee93c7318bc3b47003b483de8b41f143690548668f2d1ccee2023fed70c360d431ed8fce7dd87b925de80ff01f260ccba7cb89494539ce4eb2e35b39cf0be277f443178cd1}
\pessHexLine{2df1efd7e984efc1f1e393576ab4d37f93e54e49324b3f60807472a4b66a88aee3468fcfa719201bcc70bc164b847af3e6e7dd32f01878999125dd6225f6eade701dcb3dcc1faac29dec727e0df34eaf728bcd7c5fe9ff679d7dfb0e4cef69c407eed7dea196df726c0a488ef6f60ce52e94eb39af6bb979ee06026286cb1172b4e42b6b679d93573133998c84785b7ba8feb2f27045595e4611aaf29eff28fe}
\pessHexLine{05504b03041400000008000000210090501d8fff0a00006923000025000000416e616c797369732f515241434d436f6e6372657465416464726573734b65792e6c65616eb51a5d6fdbc8f15dbf62fa465e185eecc321402eba22961334b85c92da690b34708915b932f74c91f42e29593ef4a987e2dac7027d3ea008d0f617f4bd3fc5bfa433b34b8a9428c54273411c93bbb3b3f3fdc5a87959e80a9ee5225b}
\pessHexLine{1965c25f9f3d9b7c3b29f258cb4a4e0aad655ca922ff46ae46a3cf1ffe02dea5124c2ab44c60a6b4a92015d90c8a194811a7b87423938795986612b41489d421bcaca014da4803159e1571558b6c2492444b63028632a02a0346cccb0cd166622ab300eabc14f1953d14b7740420f2044a2d11a53423da34ea32c763577205b994093e4e577c2a973715e8620959515cd565080f3f1fe5622e0d2296f0f6f9f9}
\pessHexLine{799fdb67962666b528650eef888fdf153a79ab8b4b2de670ce5775562c5c0f0b1f8221c4740ecea451492d5f88b9ca56f6f85acacfe218e13a0b6722bfc2d73aaf547ef93c8f8b047fb70ba7ea9204d7bc9ea80a6f52955a488b985844428b5978aa189dd0abcee2cbbc929752c37a932834a39191555494b4067371f32b29743595026f3afaf211fdd9003893f1a92cab14bea0bd518e5c17f3b2b656602c23}
\pessHexLine{a3d14268c52bdf2f0d14069ec02b85e673f7c3dfff08de045fdf0a14284a4b1b60081f09a9748df6a2259c17b546a5794bc811140ff9b04ca5962380a2aeec123ea38024a172fa2268dcc68d59262e71e3856a16e2b45028ec860ccfedf8b84526d30545168a3c21d97557352b52649dc551a9d542541212390353cf2744cdf72dc9c8e72d3e4dc217e4383e780b20377008721f9e8c116f262ba8f1b163f4c8}
\pessHexLine{f693f1d28709dc823d8370bb1d356429b83356d893306116c35898ead573a81926446d2c7c7ab1c2583380ee53683907e7a65176181f481e40fee0f1dd5f3e78fbd8f04356de183dd6711ed1db249c17499dd5e6b5845bdc90371835c0dbc1f1998d3336dcf4d9be0d8fc205aac82bb204af7cec33611c60dee0c56bd2e88d643409d76bc66f84341a9142e58d8cebea30413476cb470ed12ec15d115c634643}
\pessHexLine{40773ffdeb8a241838758a12bd1e2321bf051d755fb5eaae43f28480e5d0ea3d9c8bb2671e2dbc6f210751750f781d43d9d63279144af813216bdd91515ea1e24d9d55773ffd7b346accd6f285e7f34b0c4b075bee476cb6919a453f3efe6cd93c3f289aa78f1b356d94b4e18cd42d4d55ce67f197b5e1920df391db3e65542d7913a5e35a55612c75a5660a73dfe621a3e6251479b682f79d2c7a1f57b2dada}
\pessHexLine{0f59e71a33544021d4311ea12d05bfe165ca26285765529984d35a6549e444e73473c17158e497a8676f5adc9c57b234c47a987066f3c35b55f23b1a10be398147eb9070a272bae554921d6914439635c8e1d40f2b24c380e712dd598d641b7648636f70a0a6919a1f1e6dc7402a4364122d558248bdcde4d5d84c93849b1bc2d2e6a013cad09e7b812397da3e6234a95848e0d77bd3fe8868479fce6714ebac}
\pessHexLine{fc40607946a96a09ef5bfa5031524f0a5418d670758c9c4d55f5caeaa339c046f37e1f4b817bb6aa479db3de5fd4395b47480540844133b0c519172a012a12bd969fed4d70f7d77f50029fcb4bb12df7b5b94658ef616519498ae5f7f766ebcb78a6e63ccf8b70f7e7bf0132f05b1903bab5a7dc8687d9cabfafff53cc625a2c6e3e03878430e5c378239f756a449bbf2798346edd8d9dcb407d3cb424834e7f}
\pessHexLine{e12cc115478c34b229e3a2f5a8dea6153b842195fe0fe1a44013a5e2282e904a546685e4985a2fb0e0dc28d3b94aa78adc55829c4f8391cae3ace61296402cc788639916a6775a192cafbec3170c1c54b5af4da2bd988833522f30e47d5a8b10b8e19401137722a545778c108e2d7c58cc5ea31d2f415000f7add64fd06b1226c23178ae6ee5d3e33f2c1bebe2c04f3164cce546cb51685673acb85a180ef54d}
\pessHexLine{d13194fe014eb76c119750439bf4e17598646c2d74f7e33f9dc10e9e6eb3eb108e63c6b01da5f65a72e414cbc4b33a44731dcab515593f5739be8301630d066c34180e166bbbc652290d8f821459380e8fb85820937e93dbbe156155d2b540ca5f9d7e1596d4bb19795dcb3c96ceaa6d473bd2b8aaa81fee34a2d6fc299b110e4b42d3715405f50e151a346fce85b9ea1939b66e783b36c53fa75d8357097d29}
\pessHexLine{5de774a099a78b35dc6213c8e26d30be6b6eb1cbd60fbcf499a57edb47ec31ccb5d4c6a117bc1c8a6ff46723f3bbecbc2e9b9ad29f3b1f7bf943ef363cc65e73c0e97c720f9f0e3cb9fbe183ef63e3d2f5d71d54dcd793a7fd8aae479aa38dafb5043a67656afc43a2018169023b1d4e516a06d3d0a0a491bb5ea34331c15dcb1efed4829179e64edc773ffe09dab287c620012fad9aa593a2c802078b8edc94}
\pessHexLine{6a6d91c357ac9ae5a2b76cea926750664c1259c7274c64acddb776da93a01c3b448e0dd60de0491a8a90f3c1caef9df534ca819a1d3f44f9be32d3537834ae742dfb503c9ab2459a2b9a7a4a42635d17b3cf59fc54df4c09902e704eedfb5403b55861634413b216c61d5a7b4410a2669c305ecf98420b8f3ed5b792188b3747a56782956f8d4466984307999e09daba5f43b2d79a77b42cdcc1efb7e3d1a023}
\pessHexLine{d82ea53ab02d46744c643d64e59c93326c29fac82279dd418409c845bf751ec298d6042b1b9d280675fa938196c65a27d26db1b009a068c73686edf63672abbda66d759917b9f4a94e26761ad6b458beb0a32c6f9b7fd7dd7774ef8881fbd1afcc39f9546329fd427227820b063565a62a78fad5d79cc5239165bd42145fa6ab08ab63a432a37af1c961b108cffff73f5cbeaa4aa236b1b09e558cc95e5f4c2b}
\pessHexLine{817685691effa25360860fe6721e440191886fc4555554583138b6bb26883f18c404a5762e153af7077447784c1543ff1e2382957088512246621b24e7587da053c5f85c02be6e9c494d9026ee8cc7d0a2aaa446aec3d0a7239e6da770a72a1aa42518615ddc165cabf634950e2652b3d9fee32b777c487a5813b10e3b76d62598e25c60051670a474c4bfe1e12ff77d888d2231914197b54898d8d941b60a1c}
\pessHexLine{9ed9fc985867ec8e808baf40cfb2356ea2edf93562df19a03952b453ae31afad8dfbbee64da2b18feed8a61c898f6d285bf43941918442957fd705612658a8ccc5ce4c54eecb417d166d1a1a4c3e6d2440ca3a69c80a9be4209c20ac582fa036d4a731516b7229f57c23575b35fff6fcb9adfabb7eb66b04ed486bf9b06c75530a139b1ab2fe14f1b42ab4da302976a5f6cc8e1bc64db90a335dccbbb9a3e972}
\pessHexLine{1b80205d5cac0b191e846ca5e40b5489d71f327607046eecd41b1cd9b90fe752bfd1baf54abc3d9760c356401102ff4dd82b835f46e07e9af88341b0abac43dba4bad12bd9eca10887a67a682c2dee8034d0331cc7e20177b871f7063267765b4940abcbb49b05d846c5d4c8bceac5855d296f4c39b61712900c24b11fde08c885b74e04a040d7180a273ff78c14f287c714c65fb77664039648ba69af9bf0ad}
\pessHexLine{1bda4158ef0cd62dbd812f8defb047cff08d6a9aed48e16d7e4d0c5da9b3b45f816cc7f781be4dfcfedb025dc91581b45ffa7e7bbbab7ba663f7ad15fb2dac6d220a73f2bae77cf23a70304944ac215d1c0d91dd9d70560f04b98e4a76a29bd773a9551cd9c9722b7b97e174072b9942371f1c926bba35712fd558e3e9a49a4fe76debcf130e4ff4ff7ea6d8d90e1ef88d6260eeb239d1ef917ab166c5f0c8fe}
\pessHexLine{d3924eda63bce82447479f7983c4fb0f8e1ff72751827bdfceec362a90b4810b8e9a13571fc96396b9cd0fa9a3ad61ef3dc6c5f64bebfd3e2cb9396d5fe4e45157fb67644c6e638f4237b1f4623d626fb48634d097fe9f416fb128e97b7d72666f688a8e49c81f5dcd03ef8bddfaf469ab138e5c97f9e0c8df67a90df71b373772b8873d1cdbc145937af61884935bf05a5434b98a6ea52ed019f01efad9ff5f}
\pessHexLine{4afe07504b030414000000080000002100a11f65e4aa090000f71d000026000000416e616c797369732f515241434d436f6e637265746541646472657373576f72642e6c65616ead59cd6e1bc911becf53540e0166acd1d8a27f1650c400366d6177e1ac159bc91e160ed1e234396d913374cf0c6929d943160b23b9050992eb5e1648f204c9398fc227495575f7fc7128d1c04a167fbaabbfaaaeaeaefa6aac}
\pessHexLine{96ab4c17f034158beb5ce5d1af5f3f1dfd6a94a5532d0b3916970be9a9db444699d6725aa82c7d2d452cb5e7dd3ffe193c8d632df31c845645b294859a82486358a975561c2fc4a55cc0221331cc320d4522616ad16025e258c6c02abc82d44730460161015591cbc50c1442c326d371c8b804a1f143b6040627c5082a5645a965ec5d4ad48318e935bc2fa5be8ee0f8be978aa5cc57622ae1e2c59b37ed4d59}
\pessHexLine{f3bf46059e97ad640abb6e81d732577129cfc5522dae81c768c185cee65a2ce18d9aa7326e8e5cd0ee9f4ea788ec79b92c26d98afc064bf1e173297471294591c3c9e307f4d311782da7cfe5aa48e021cd79295a922d57257b087273009eb7467ff3c8ef373964399cc24b9517b0fdfeefdf823fc2af17020dc11de81c5822f0bc95566b819e471fa29396781468b24a7128075fe01a7796a3004e3dc09f852c}
\pessHexLine{6045e84318450df128bf5e2e41b00cce4727f8bb168ba12fe8edfe281a07f769810b981cb67ffa67437ad095fef97e6923cba22835265b2eaf7136bb2c844a61fbc3bfcc3f15bedbfef0eff08a5ef46c816f3d6697fa1de9584b363ece31e0214bf150bf79f1be546bded744ac568b6bf3fa16a51281e209bac76f8181efa3ca20bc0a02b6f08a5e8fd0c27bfe3bfbb1b1a57b8ac682ca7a00d6fd4d7d4c4dec}
\pessHexLine{70a6528ca5f85ca56c973509112a8308fb820ffec159db79b50a1664276cd0933c54a6b36c11434b6dbdb4fe3c122b77020afda50a42d41bf82609bf1245849774b22c1793186d5bc8590113fcc5bda338cfd3b87c3fc9669345015791ca5f16e18dd4d90417860cbc17c56e6c17e65d1b863c617c4892cb2cde91dc193786bcf5bc58ce5cfaf037e842bc3601f837f869149d2b9d177850e69ec3063689d492}
\pessHexLine{95dd586f9aa53824d3422bc92eff2dfa2dd351363b4f6156a6a010018faf9286e12fe1992a500c65d03204f66fa201288e1e63d2348bf142a7c6a06ff79ac67795b05332d3e59c0da4e0a7479f518ca169515ec815f851232ffb78d6292609bf63075dc02080b33fec5b86c7a0d0329f2247c0095a30c33c91a0bad321dae05f9d0e71f001f897d710cb29ca06b70362f6c1bb8b35c4610efa30079f84b96f6f}
\pessHexLine{8df83ed8a81d531e0570d2328563b857eee1e1263bbfeec03c3e50dde3bbd469acd4e0db081ca13f6efa1cfd2480c76d188b1267a98489094e9d6d5e9545233c4d0cba900383dac2b141edfc7fc0f2473bcbb1e265692cf4f501ab073bab79e707ac7cd25a89c4e6185eac913f80a9bdc853b49c6381c5e02873bcf0444372cca0ad1a2af216c34103e842eb085ea1177104a30b810c27425a43b408bfa35e81}
\pessHexLine{b9259d63b231459e0e8d894b5da86339b17ec4820f7586e8e405acdf756ae894741342986b4a4a584608b61fff6ab3126c7045a252dc2dce5a31021c766e1457628bb6517191b00996b5bda11c790683df6d9a14e29c1ced7376e31864dc20920864351dcc36ce6d1c76ad6ab0908a3d9cb763af7fc9a0b3a4196f7d2bbaf22ec2867dc9dd5ac529beaacb5c9537d5466d69e6d171353a6e8cde51ea3fa5a6ff}
\pessHexLine{a25dd019de64875a81cd16fbb0cd741f5032e650189fe1f1f38953015e482ef158807181abf23c43c3b4df5abfdd2812aa02397e4e259b23ac52f0252b68eccea96a129e64fbdd1fbb72db3fffe836766fc7857bcdac2c6b817fc7e07d60aca579137ac1b59a27843e769c4c7e1078afc9ec7adf3e29eab821a8fc200859309b31326d3f89f795fb0db59a702bc53797ab7d0d9c8816954646cb0c9ad63753db}
\pessHexLine{88afdfdd1794d56be23ecd0bc90961e7987a6d9c742a766da978df709682ed3ffe0bd58655fa92b3eae94efd6f988158190d9e750a62e4889db58e58ae45e10513c6da65935abd6d58e414d1995437cb647884662ec9d578429cf17aa726df62b6db9de3bba65f31eb434b3be7b278b190cb09d1cff040e30135190b5bad505b0d25edd0a4dcb0954dc366a20c5d160c2d1be5dc1ebe5a99777613f7ded4243f}
\pessHexLine{ad2890136ec9e569369d50ce6910940741d8377c123496ecb01ab7a887abee9918dc8af770dfb247fb261edf8af72408713f13ea67f87cb48ccba97c390eb71fff663e3fffa290a1a9c96f6dfb553f6b30b142bd13e583641cf64e612a48be3456eccc6340d8f9de2946757ab71fff022aa4d777fc7a451326f2316d60bf1dba3f13529843bc367fc956f9addca5d1d31872d1e40b0113da7cf81955deee947b}
\pessHexLine{faf31a2352c7f9b05dc2108c5b035dd24dc16ffffb0fa09de683692039c85d3076d02888bb43061efbc89e2746dda764500f9807423850a605f2bde76aae8afaeb8b14cdc077c33e5f8a329d26cc27d1c72526d1faf601e64424a7390ec68ac6f0a2ce74b66469433a63af4ecf90cd78c63e70b3f58909669b9fdf763c6b6893cb53f84d8a99f98a620687549ec838721fb817e52e142bc617a65c6044958b32}
\pessHexLine{ff4ac28dad24ee411f979a1635b402254d69e345f394ebc61614ee1ad7800cbe22f8ed366314c5ed42829018a76594618e721e102b3cbd18ca88cfbf8c660b31c7b76992293ca84e043b244ca19fe02713c99d676b7e213426ecaab9bf8d931b002af8777372945bd772ebae90d16a11cd9767187b589fecd419d376ee22dc448bcef0bc599e1718585f5bf6bfef90e9e7994a29449edb56c8340cfe256eb47d}
\pessHexLine{a27460d6a863a6ce7e1fc3082a367dbafdfec72040c2d56c34f65871485f4132979c30fa4db3b6b1dae31d6e6fbdd27325cc75a48c55ddb21146b90993c09e55102dede3366af2cb148d28f88191bf123a97cfe89b1f9b74d1b22d60495ede492b11230730b4b0006a06974c7598a536293006796af3c68596a892bad2567b84d94e424a0f035c4a257f4df6ddecdb9d7de7dd372452ceabe9aaf71d5921ec98}
\pessHexLine{6d94e3cda8e2b5a2c7d5fd7237bdd169d6b9a3ff7e98bc05e61ab8b593959633f5a1ba5a969642b2ae74d69c975dd6d798600ff0297d893db9c39aa8c6e30bdb5306b5e2a2f8895a96aa2f6db3de41b313f17d5c683f174593c0bb73aafb18596778caab3f419207778cbbfd7733a0fd9ec8300e435085d92d9dca0e046d111a79af9941f1f45dd051dca212fc751f4f2ca3169652efcd120d82dde2d11353a8}
\pessHexLine{de42498f89d06bbd75e90e7eb553c01dc9aaf292bf391d62366da4272e8c8e79ddf307f736d8fecb745e244799fb141c0d1e568f430e81ebb2351be62e3c8ffc87fb35053465f30d458b0d95a393e0eec464222eaf1e45b1c31a461a134f2a497d87e4a0f31f48f5d61d677667c80eb487b88f66ba697b197889fba22ded4cf09f26f06c29e7c2f3509efeeef85fcdff03504b03041400000008000000210098}
\pessHexLine{badcb45c040000220f000028000000416e616c797369732f515241434d436f6e6372657465436170747572654275646765742e6c65616eed574d6fe33610bdeb574c6f929d28b18b6dd12c7248dd383d7481d4dea087a2356889b68948a44052719c456f7be90fe8b1b7fd65f9257da43e6c39ce36bd2c7a8817814372347af3e60d5f56e485d2962e24cb364698f8e7c9c5e8dd48c94473cbafd926532c0dc4}
\pessHexLine{e782262c15a5391c3366fafb325d721b0427c75f1196c79a2f45ce69adf42d49ce539e92559433cbb5609978e064579c1256d852e3ac1077cabae89498d66c63828556b98fc19e904c6f48c894df2356abb589e9f824902ce7a66009a7ebcbe9b40b7754656e60a9824b3a54344db81169c9c72c17d9869ad31f446285f2afbd76d02e92841b130486db992adc116ab9ff91336de79c59438337a7ee13041219}
\pessHexLine{545e9496cd334e86fb3c4170c750b7dbf9b036a40c9dd14fc2587afcf8d71f148eb0bc661ae5801e433e220a82942f28517cb1c03102e9ec9cc2af7b283ee3726957fdc169d41bc5199bf3ccf4c2c13758aca3def0f7ef7ae14e50d41fb651fda1ebd031bd07affcde6ad67400406d599030c408946ac3a960062beb7bb0601af185925cdaa340c8242bd19465d54325ef80da51820e4b66c51da74ca95be4ab}
\pessHexLine{7ae99b8550a579debc70d6a4a35056e545142e8475ccb4e01ffffcd4d5573ccf5402414501e1136aaf493c318ad3f3f6a913f042e183df9e726b01d460e316fac1de3b95f288ceaa0435985f9c4a47f4402ee6ecf1e3df11de1c56d48ffc1aac8683412f947e75f2066f4037e61ba4c9b8a54bdf9ba13fdc0fac436e5c88020b7a9a30e8a085ebc0d731e397b5b88ebe72d19dde12add89d9b2a9d3a560e5587}
\pessHexLine{c2c6bd9bfe550b9f88150594df70315bef86473144228d8ff3b95773f7a41fd7d95c95a014f0a16426318600e7234bb950598a726ee8ca6fa0e2c4ff42342340785a64b85f65ef39aea2aea0ab426809192e75fb8e73fc54071aed6f8859acc1ca76369a4e1fd658fd3cbf67899de52a9d250c03eb24daa4e32edb6ed3bb994f86a72ebbd346a5b6096759ac0bb59e657ce6bfd5a29d03ec5188f749a5f3992c}
\pessHexLine{f3c8af3277f509bb8a761b81547b90db24be25b88df04f46f1a0415a3aa437adb26bcc7bf744ef724714750b6ffc42afe9d76ad67ef36bcf490da2eb0fb1710d33db8e45f1b0424e615e66ae70f785ba714f4abec4c6c2525579a18cc0e521ec268a1ae0a80ad007358de419c45e43e001c676b2043bc2ab6537aea6b91d80fdf6fad139f040387cca56d40fafaad3b6c518a63475e0f0f5b982cb270553b88d}
\pessHexLine{6c0a14cb95dd0f748c44c1bec8db81bbc255e4efadb7549466e58b7a5bcd80b7936205d70629a3aead34db13b51e830fa569f4226701906dd8f604bf99328f0d6cbeff6db46b3a3967a632fcfa8d3467f2b6729f23da1acb1cd38f424a69118bd136569795933a5b7202c3e5005d1b1c335c42ce886adf6affa6a8cce7c88f6ceb625e9f1d436a90fc3f1ca94133758c1cf6a56e0fbfb83fbd482bbb16f52285}
\pessHexLine{ec59d7f3343c6f606d23bd9abe8c8f1d22e33f59599dcd7d5ec2d3abdbbdbaddabdbedba5de7363ce07a5ca6eee75fff8bf80f504b030414000000080000002100c28cb4fb20050000590c000028000000416e616c797369732f515241434d436f6e63726574654361707475726564576f7264732e6c65616ead56c16edb4610bdf32ba637d2a29948695140a902184e7a6a1ab709da8320082b6a242e4c72d9}
\pessHexLine{dd954c1639f45014ceb540d0632e06da7e47ffc45fd2995d92926cb929d00271ecdd9d9d7df3f6bd59caa252dac25929f2c648937cf3edd9f9cb7355a61a2d5ec8adb2df2bbd0c8247a79fc0b9da94169750088b5a8a5cfe28ac5425a815d80c4116c5c68a458e70890d8872099568722596b0c5d42a6d60a55511885ca3583680e5a6402d38219d809a7e577c1e2d582dd124f042a4991b35200d6ca5912eb8}
\pessHexLine{4c3181d34741290a349548112e5ebc7e7d88fc5c5476432919bc0902556109ae9ab3344563e07899f086e1f35f175aadb52882c058bd493915559fe7540721b8ca086d005ca681317c258d85db9f6f68a62d786ff63dcd5e297d49333c201e4fe10d9155a0300c90c834975464aa8802489961030b653358480bb234159dc9243b3e73aaf6742bf20d06424b9b1568654a8c0032554acbb5a48b6c79a4048ea7}
\pessHexLine{25ae0858ca105ef261b7bffcca58e0afdf5a7c6f613a83c933081fc7c3c88d17e3f1c2d0140d0072b410520dcbd858ac4c04e389cfb7306e3d0ce50a162c81128680b941781c0d4627bb2d83275110d0bad258b8ad73fc01c2ba054409217409eb28194e2ec47289cbe7581a4c9815a8f9c0454367c972b9f16cd47045e53baca5cc19bc5ee56e98aa9208a40099f1742a0cf2f88ba7cfc0c8a282299f14df3d}
\pessHexLine{2496d9ec0e44776bc7418e264f4eea24c7726db3c1f0bfc073905499372d2e564d9b78cea18ceb29a802d762a79d05d5e4a5429221c991b11469876c6565b9765eb4578ae0484b2ea5dc5854b60192328ac22401e7d0986eb4915b04bea1568086a060ef5a561c1692f4d86574ca33bda852ef884eec21798045e5e96295f596d913d9ed873fa6b398fe8d6e3ffce9e643f251cc3688c6e3fae3aae3c83e4223}
\pessHexLine{1d4c2b1d94da4b920ea1a4e3312f276cd3d8a51a0ca376ae336aabcf4f076e96af9c51f54268d37ab99aa3851230ef821d84c81d39a94d52880aa8952c93153783ebdf5de49dd80e4a171fae362c20a28acba50e111aba7fa89351141d939ab9a735ac05e5260e487431fd74443bedd5bcc389cf81d1de205eb08eb7b8f6f1b02fce16b0d727a1ecc4990cf9bf51dc9a3af690e357156373810cbe1bafd13ef7}
\pessHexLine{13a4adb9c17c353be8b0be694358fa6e19ddedb4dfb977847b2d9487ddb65f79ef56ee765ceaf45bd4bd3b5a27805520b46603799db3fa571b4d21ba7d772afacb47076c871cc596d812444db9ced98455c3cf9f6bbf55462f684aed97a54637e48e4a7d4dbb46acb1125ce3c372ea792041f85640d71e78bda7f7c4ceb39e1e5a70c24bac3ae3aadac51d4b1cd08df682e8d2bd5f4cbc68da26e946691cee19}
\pessHexLine{80b53a9c9136628aeefdd3efe867eeef1ab95d4e52a9f3183d0e7d6d077ea363e76b36fe83ec849216be94e58e9cde801db59d01a77236a144539950df9a1178ef9e0eaf8f3e52e2fe3be06afa7f20750431ac0367ef631c45ff0ae4680f64fb4e3d882eebcc14ae58e334b8fe09aadbebebdac45532eaaee1ddcd71d8ae27bebb099f9c6483cfa3ddbd0d467d33cac814acccc3beb6bff1b3e31b8ff7b17baf}
\pessHexLine{e643bdab3d992c48095d7135842d77d17e44e63e2168a3ebad0d640d27773b9a7e074cb3661675fbfea92f928c3351aeb927efc80341566bdaf5239db3ffa6b8ffc67f2da8a76ef2b9d9a4e9accde09ffcfea47bcc1e58e8ddcd9c42f5154c4da6aea0bdab494b3d114e25ba84ee28faf499d3717c927f29bac91ce7fc8bbe2233ee347378fb2cb15a94c6bd7f5d0efa94436a851ffbe6fe1b504b0304140000}
\pessHexLine{000800000021002b19d864b4080000d51a000029000000416e616c797369732f515241434d436f6e6372657465436f7272656374696f6e426974732e6c65616ebd59cd6edcc811bef3297a4f22236a766d602f93cc265ad9860d780345de64bd10064493ec197696c3a6d91ccd508a2f9b60b1c72040ce7b0990e40972cfa3e8495255ddcdbfe158321264604bc3eeaeeaaffeab28b9295555b3f382e78d967a}
\pessHexLine{f69babf38baf2e549154a2165742d7aa12dfa82af5a439f852e2924c783e7b55d4622daaab6d01e7d4b64a84feba923cf7bc4fcf3e61af5251d472d5b03a134c6c645d8b9425aaaa44524b55b0245332116c272ba1e1679dd1c175a5b6a548bd7aa7ce6259332dd705d0959558c93de3454aa7008f2c78d5b0d8fcd2db156ccfd8d9a75ec13742971c385f3e7ff36628ce457bfb97b2d69ea74a51b06ef13c01}
\pessHexLine{09746fe18a17dfc1e316e428d6cf8b44c1adeb76e1995c0397f611589ea7a9ace58d308cf1fecb4aa9d5ec99247688f4a87a3d2dea4895a49a0ddfbf14bcaa63c1e182279f7f861fcf4bc58af481e099afd99cbd81a7007ebf06a3b02f95cad97cc104021574e8291c832317f0cc74603818bde39d8607d11a467ed3e775c058cf5639afbfe2658be2f4b4f1bcb29237bc1668181066c34079ea465411cf8ded}
\pessHexLine{ee4a6074ffa7bfbe677eea58fae6e7658e862a8300ee8e11f0609b40041e838f9fd9add90b55f13cbffffe7be6afb605db8326623d84bdf882c57a968b620d4eb58023f67bc05286b78060c494f8ddcaf21b74be9ed6fc74b6012169db51123c5a1e9a7f76c3f3ad081606fd82c50db09645ba354e9e9167c3d21f5821734456ad727afc55a20acd3820655cc34fcdc43b56887dcd2480fe82006a8839a68abc}
\pessHexLine{61d70406ae8f902cec23a715b32cb325d1553b767dffc39f8163d8891511d24816601b2d9687769318b0d1aa529ba8e470e4d196dba12f41800eac60cc06ea83553c6035898a7a6d2c93022950bda623f065ea84e1a221a6e18c4fb0c84429f10c8e1a6431380bcc8f1f75de800c172485b5a28a6b2e0b76ffd33fb23c44cfbfffe99fb8d9728e6c36b36818e01f919d10ddc90708f142a30420cdf88d403780}
\pessHexLine{b3fe388a5216b12c0f66bad96c6675c5c1797c1facbeaeceabb551d347f873c050a78163347dd909059fd873408a724cdf6df8e27e0d9614ef1c53923c3874335e42724cbbecf0967d0bb6fdba29c57b7677095fdfb2fb1ffe028bf813f267f99ea4bb8350710ef6164eee599bacbe7d3f991f2e21baf6e063d9c9d45ecc9a411ee8eff9fcf43406ca3de4b7e051516d94949dd01a4576c6321bca7673669765}
\pessHexLine{76a8938417aac09ada0fb99d66aacd6cb004805ed2e6df5c587c387bfb191e70c96fb1ebd2a09fe1d1c6eda86ec7282417e09a94ce2a013263fd85e0abd4bae21bf69211b0a03d09ba28b06ea2d79a14e9ca4300faa3054ad531eae23a5e1a4a4be51c67d12b4b1a4c7bffe3dfa76c438cd20772fe22ed657cdde2732cddcd477387091d83c3193f6d73313ca025eb0a9c4155f0f4ef7f99c04d449e232adfe5}
\pessHexLine{ea91d8e070adb41d63fc2439547b96b9c7ced11ae768f8199510b3444e05be6c5d8d505ebb3a609e3acd866da842110f09ef724a9c6db15239365dc6e2d609dad2d2d62213cae62ef80e756a18dcb401fc3a81c075d6a210604e798bbd949e12d03eb6a914e445475e5c2f516bbd34168977d1ada8542457ab19889ae996d4c61c301caa8a2384aec292f6b9860e7480a4a76cd221affbbc2dab5b76abfb7c8e}
\pessHexLine{d7eb65ef4c3f19f871636de422a65faf8d8ca1e980c941c1877cc01e31ffd7988db7493293c5ef019aed9206aa562355378f5775f30855378f50b59a5675f390aa9b87553dad46330e7c50570de90a34d533960df870e4d8dd33fc0f5f6c0b522cdcb92923e8a48d55a90cb2274eff260cfad65f5760c955ddc6765d294a902cf206fe874bbff87917dd8f66168f38c52d1b98c3ced815dfb9598b9a545e0996}
\pessHexLine{c2f0516d24d6dfd80c68b6e3c33e46bb314b5610fa50937632ad334dd3952b58e67864f846d4fd4cd52b5bcc82876a95a967c4e6bf2d61c7facea73f6ba94fc7a7adf0830ed34fcd7867a42a83871ace5ed1187494a3bae6d27e576287f7d82dd07bda7c5445edda4eccefa1cdc02181d3b601edda0cbf9c2f362adde65bba19c5a3fbfd4e494f02020c16a078a4129719bdfa43a18289ce5df70a9c1b471098}
\pessHexLine{091a13bd1663648ba24d78486bc4efaa085d4eb681db7b9dbd3e80b26835f7c0e55d33ee5ad7897b4d001e0e46d85590cf8f6e6f9dcf75c913af486664702b6ce75fb327d45e07a463cfe0a6db96de00726a591bc3128d99eb2bf332e155516e41357785eb23dddcf602bc03220fbbea230b96b408a88b2de58daae7f35287999ccf73359f279883d1c3680b96c35c8167cde7c3ab4bcd124d2ca230220f5d9a}
\pessHexLine{4c74c921a360b249858d15cc79a31740b9aceb5c9c41fa95bc3020306f9963831c34b835d2a548d8dd8eb572fb4643f04882929c60efdfc1b19d8b7b79436fa4463ac2ce7f94871e93beec94ba77d1304a32192643b8b10b5f89ca713065305b8bfab58e9fb1cf82c5de112540f4db022cfe1d3ad9f3bd48b6548428955b52146194678e8c36be44653d7fb7e5b9a3a6217c603eab14d4024e934c4f8d40a3e6}
\pessHexLine{a2d5e47e3c1a7907ddc5fee1ee025549846622b69aebd30101f08fd42a1a72689b01ceb61a910dc7549b62b2d2e8576f63b021b0f60e1a19db79908bea7e1f638aecbeeb610efa97167ddb9ec7bdeec5d0a3c2a67afbb6072a87cd94248a83568a743edd4d8dda0ad3201d73a5b037244cf4a2a17b8bb8246cc9b83fe306c8a0433b06f0ff0db1d7441e82ecd7cd126e094b7c0567cb25790c929aceb11cd091}
\pessHexLine{67ea8c9718f3f73ffe916592e52aec5ed0e297c53525c9e560da1bcd1d4e7ae37d8003b266089102208e00259e61262c4c027188cdbe4ff53f7119860f320cc08581b8b77d3bd8ce553b2ff73f1f9d8afa3dcf40f88c176b710cdd7c7e04d77cfe18046c71007c6096d3d331c4b1cbb8ce219b70a72e55802dfc91932450c8c3d1e2c499a778ec00e4a3e89e8e1d03ff3452083b0b393ffe6504ffd041cc1014}
\pessHexLine{1d0c42f4fe8f91bb93abcc9e02f3015f184026021466fb7c725e6d03101a837576410a5efe6f18e66ae7f879d0183cfc979dff00504b030414000000080000002100b9fc25e97d0700002716000028000000416e616c797369732f515241434d436f6e6372657465436f7272656374696f6e4b65792e6c65616eb558cd8edc3612bef753704f9676348a274e2ebde900e3b10d2fe224ced89b3d1886c096d82d}
\pessHexLine{ee48a486a466a6ede41604c86db18b3de792c3ee6bcd936c5551544bdd9a1f1bc90089bbc9fa63d557c58f2deb461bc78e15af3656daf4bbd3e393af4fb4ca8d70e2b8288cb0f6efda1433e9055f3e7df52a7d25d74a145f890deebc347a6d783d9b7d72f827769ce76ddd56dc09e64ac1605b2a6e362cd7c688dc49ade0a3756c65744d12ad325c9d09f3c0b2bcd432173323d6d23a616cca5e8380255fac90}
\pessHexLine{ab953042e5b0d2364d2561cd69262418312ce78d6b0d2c35f2423b265521ae66124ceaba691dac2f37e4cdf25a30c59dbc10ec128263569cb7683465879fcc14ecda86830b3ae5281527fd01e0d8b3996e8462db353836e469b0700a8782afad7252ad9faa5c431ed6fdc213b996cef65f1f4b0799961895378cee21ad7a953e91640e53b8fd8859b75ef2355f56625005e64b33aa8b152ed30de5bee657cf05}
\pessHexLine{376e2938f83ffafc21feed089c8afc89685cc91ee1deac31f2a22ba736a2660d375664b9566bc3ded74cb339bbfee93f3fb288c3a717503916f9ffbfac3093751cc72c5a4eee69d89b31f88b6cc91b01323cad7943926925d4da958be5ee0a58a3ca75061f6b5dc56c4e6628b4c798594ed55d6c1796bedcf3052001640120ad4723676ba184e1957c8715eae42e015620f60353b2628b2f015f56a0912ffef2}
\pessHexLine{2500b26e325e55ec4d6ffe2dc9424e2cbb625796c9129428a4a0d8191c9844338c3b4647efb6c8c2866d6c50674c2f1d978a5dfffadfb24acaf2fad7ffe121281f289d4af58f8109e6cd6a556d06e125a00a2181d9b27c3b51510f948ccc5848af65da86fc426d21e3cfd9f30754e8df42aea34e8b3d67241fef556e2bf1e00691be1cad5ae9aa0881ccba53bc2151d0c9e0bfe459aba86229f674568855e227}
\pessHexLine{03f552b2a431439f0727042906e9ab4e7421d8fb4ba67ab016fe131ccd71b3160eb0939f095c7d06d956704a163a0ad52275f008d616105a0ab3a96151ca0d94b4164ee6f0054b01b0de365f2ab0e761c880ab39a60ddbe08b1f6ed2b7edd2199e8309cc4317d251ecbf76a11ddd6e8217058b5630ae4b8876be80234467f3c5a7313b82f6db402a725988d06f53720f4772bdaf422bc1b2fd9c9e0adb568ebd}
\pessHexLine{ef73ea531732c5bc8b4f8746f7a18786324c5476c1abf6036be48f428a362cb2eb9fffc500f3df8b9c5da2263bef70eba54b075f3b156f7531553407aae5f956d47b9e143def3ba2475a5f41af16a702cc6cbdf6b95bb049c0b8c3f38322ee9b63d0d1c143b235927430251fc9b78dff172d1ef7e808226197c2b54ae719c26b8082877142cb7bf0b871e3281e589b4055021eb277c2e8e41bee52b8a1db5cbc}
\pessHexLine{789d5cfffc6ffff9c95f9d484a9794e7dece5e4232688d647f15d00e7d8e58ccf77a7b627eed41698c21cf3c7a9dc8efe11098623ae9892f94f203a1027370699c61c126c597adc4345fce1788c8a89f8b47612cae802f39a1683c8252915a05a079279b8e12d9b8738365473703a461ac29dc32eec5538a22c57cc07ced2018fb454358012b708fd0826eddc1a364abc01b601305191e800b6e1ba47587ec99}
\pessHexLine{367053da9668ceaaad2aea69502c86cc0e2f39626748148b841897a8259cad987534ee4c6c18f0327105c3aef29cacd2faac6d42cbe89557bb8242e0855cf4ac87285a181c0482cef59dd56fd847d6ff8ee172311a2dbd3a82007637638a12952860c3ed7869b77ca644d14dd8d1fd4e37b230f89055bb2850412aa0b5f79a64179d15b5441a340f880ace0205857aebd6000feec049a4690fa921226216600c}
\pessHexLine{b0dc33aca8f0a4d6e7bf8128ff46d41ec3797a25f2962e6f8aa28b3a809b7841475fc60c3925c978e14f036c9d6dfa69ebcf47cefa791b2c7a4c0fa7eeede2a69bc75d109353f9e2901e2ede4464934dbc1dd1d89b982b5cd8c9d9470c08b470ff991078ed3db3dd69c1a245aded0418640b644a0e2fa4c0d2c8c7bd1013924059f15717efee2eb491dc1464326085c8f6deb2d662f7136a43383dea06a0f3b7}
\pessHexLine{0824afd6455bb5043fc01ec641a3aff0a4730a5643540d622657f44e9cb30f71b4b8a515466f0ffc83710b39193ca526d83b584ebca1a4739edc41887793d819a561bbcbf27d6c19303b143197ec0d9ed9ab7805dfe57df2e9c576138249b4c870ba47cd7cb19f239f021fdbccfb239db7f80422dbc1916d6b307e7baf746cf1deadb2c5353a9eb40b6ebf47a18c82814de028fff491518c3e2cb090975cad85}
\pessHexLine{6fa0c1dd3a397ca30a2a82a7a11444c331168f8cd2c989ce87eb7dc88a3fec96f7a15df829795b005134eefeac316225afc6974a9cc2c3045ea5feca89b721173b58a52cd111fafa22f9254c74b3903a0daec17293c0a322ab5b78d1167b7ab6d4706d1d46bbe3f620bca4c287c5fe48c6df790cf4f9c8e8700ae161479439f3cc87a850423d87e90bf3c79be85907bebbec1f463607f75a7717dc7abd5130d7}
\pessHexLine{bffcf6d99fc777fac167534f87d1c149359cfc963623b9a47f758cd43d5f1f8e1ce8b8a91144d8265ce313a0962aab4466e41a9e62b770e1408ec6670373ba166bbe2d091040fc35ece38bf2fb1524fc0879ea435a3cbcb30e3b1af7a8c88e862fc25e8176a5e0e1b7bb846fb2ee1585c4ffae1f3cff0f504b03041400000008000000210042ffebf1860c0000ad2700002b000000416e616c797369732f5152}
\pessHexLine{41434d436f6e6372657465436f7272656374696f6e5265616465722e6c65616ebd5a4b6fe4c611becfaf689f424a235ad222092c6b6cc892366b63e38776930011c60487ec19f62e87e47637675676720b8ce49a20c8d11703497e81efce3fd12f49557537d9e4cce8e13c0cdb12fb51555d5df5d5a325967525353b2b93e24609157d717576fecbf3aa4c25d7fcbc9292a75a54e50b9d483d1266f133a17425}
\pessHexLine{459a14d1c7a5e60b2eaf9af28aabaa9129572fa5488ad1e8dd8377d8599649ae144ba4d0f9926b91b2795514d59a676c76c374ce99ca13095f69cb896999acb854409c9d8d94281705676952eb06d72d9a44664c566bc6cb7985ec0c9564c9616353a609d16894e1c0812f97a34c10e944de30c9938ccb881dbc3b2a6193aa9394b3cf2f5fbcd875f22bda301a55352f59377c96a678326f5d52be86cfa6d420}
\pessHexLine{f259a3ab65a2abb21db9100ba155fb7959a655063f0dd997c9ace0bfa964f6b9ac163259b2176251f2cc1ff95529818137627676c34f452954ceb3d148711d5735e96199bc7dc6e1e6663c01e6473f3dc47f060bae787ac16b9db32738375ac165a1382c582b562976c29ec375b3db3ffc3564410d9ff4dbf5a7fcb75c562c58565953348ac1e23a9c8e46199fb31c54f60bbaa8608d57e7369d9883b2355bc3}
\pessHexLine{adf011634a7cc5d9c9841deff974f68f608a975a0ab85e98fd3568b89251357f5ab27953320194e0b82c186e0bd9e403d8ca98002160918856493139441329d921e385e234cdd84742035520f969a2419e00360460558a0599b92873f83a0ca3a3e8e89a081d1c4d7f128051e5609f289688847aaedf67d5922f92f0f64fdfe15189d511b16287e168544bb14a34c7f14af2a531e018a8359c7ded69e7f7c0d9}
\pessHexLine{e92958d16fdf85246c30039bc1b9fe694f8fbf5c834acd92a053b9159c11ed30427bb7670e940649d056f0c40ac406daa046b72363ab3052e8e8211c7bc1f57335bb00b54decfe8ca722833d5b36c1359af387a898d90dec28b86633faeaaf862952609ed0a461489a6c67e642c371dd14e86aff084f6b481b75bbb5a234263558ce4ed96e9538a32331194bf3a45c7016c39e2d66c85a7e76dd3dba66c1d0b4}
\pessHexLine{7a820d34dbea74e6ebd01d0ee9d9d3dd4735d2154c9c3ef8d00aa03c615559dcb06b4b9a28c4c4600cff45a08a98bf8181b8d07427538055802ca773a023d7ec9a7ea7a3c7e8b237a0c8b8957c3a32ac2ca756bab1756950c565c19731baf6f8a1728ce904389564595c953c867fbf02341adf7ef31708124dca2f3ed67cec56a86616a74999f262da9a18e2da5d0eefa977cac84cadfee4bcb007cf554b6e8d}
\pessHexLine{4e7c78baf6144ce3102e15cdf866858b503498c34359d9596010352ac1148de3cf6ee2b4029526efb0dc58e24c27e04c2002105d03aef51da2a7eaba5a13dd29037b2104e91933d24e14c06b6e5ca7353e76fafe0786ce753e5ed716d11708610057650b561eac1b5c61f3225958602e11eb5de4c25d41b9ff04a10138836279cd02eb2cbbec9511cd909dfecedbe2a5114104aa81b07418deb546f102ec8c05}
\pessHexLine{73c8427210e264029205af4f26c721781f62b9f13f20125445668e706c6177dba6a3dea6967756e1ad7560ef54f659a3d9d7adce6cd0b2aa6086feb14f714bb8808f9883153e4efb010518e506d8ed377fb6218f7541832ed5a91d297694c288785a2aee282e1060b0bc0f05ed56738d3ee65180b4b324b40995adeb78368c7cc796f9d89a130936feac363f31989db537ee96b859e3136595c678b9de4d1e86}
\pessHexLine{e36dc3477678e3e6617d476b6376e7b663bb0dd8187c42b73700f5fc651facac9f3594cef5ef9a46ba9b6db304738b2eedc39850eebf679d6c47f03d84a9cd8c319a350214a1b95c0a280330c0576f5f803b294006838e61f495a8e10b11d3b8c75d75425481b1904391ecef85e67026f5ee1f6ec55eb18d03f65246ef8065773818d4e75546907ca728292e5aaba8e0e50272dc0cf4003c2d9506b75b9d07eb}
\pessHexLine{9309f88653168d6576dd1cd76db84b00a24580a2faf9256b881170b9573121ac45bb07d2b7dffea3c1a1fd27e3c01d284a6ac8eb334b30749ff3d60f6022af04141fd17220c31cd887b7dffe73134520f4150a82a89f632a9b63b629647be983fcee30ec19c1e62c19850587dd64d49d64942363432c948f07ecac281019410f190335d50d84e96421395c03b83c157eb6e6eb5790003a90a855735c314a8b44}
\pessHexLine{29ac55adfd8dbdcd89045c6249690d5535755d08a09528f6a6494add2c0fd6982e8b127953d1e8546a88a14efbf62cd92bb9dda2d1d48555bfd1d59d201de478571944e5d67a71f0150cbe3aad2d8535268f27b0ab4487be205dc90846e184030d07c1ea04effb2078453f43ac58d6964e8e15c7ca9414418e520afa70b312a78db42b3919e4a22b92cb5bf26a63c92b47c96ac62ec4afe152d15ae416a432d6}
\pessHexLine{009868a0c49dced37a66d207c320441f71d50f568e33ccf4261f40219b48c53fc2af61fe476b68e3a0768f8866d846c11d18bba1e72e68f6f22c8a83e63c9f4b5e531764060642e1b0c484c2afa4a80e1e50de8df3ea91f8f638346d29f54015afc09293541d3b40f33209972f97c642db9c39d866c03126cf33a86c40541563db008cdd51a0bc426d2d8a4d90601b44cd96188b4b9f6a6072f135fc1ee30f29}
\pessHexLine{16b9f69332e2dbd664f99a98d65d41daa5fbae50afe18ab765fcc061d91498f463ee5ff0b9865289f8ab264de9bc36f5e76f13cc5ba9fc811d7623ed38366cda1368ab8baeb4c19b0229e4bda168b2d910b0754fe89478af35c41677fd121f80ce78a4757340320018802e501e62494e9662a41565c6df92b47ec2b0010a64253d938a6bc9e7e2ad0f2556278c50c6dae239eeec043f17326d0488cea51673c4}
\pessHexLine{fabed718a12ccc9cb0dd10d480c40e0936ba7e91f1b9a7b25a7a69d5665665332aa775734c6b51999708376343704a33587cb611dd137fea99ceae2c2f46a595a02feb82d68f1e20a483d18157d516bb628b05e7a18fb7d8a8cd97601188b9bb76227572cbf3767de79f961a7ba89f3af68fca4fe12ebb2b80f0677dc818a7b38a34e729c6ae7b4b9fdd5e75675b6d366ca3f9ad42c7c8622f168027135a0817}
\pessHexLine{df2140dbcb9a3c3edeb848434520b0df9add06f7a6b74e5d588d0676238500698bfa07a08ebfcff9f9fd70d6ba3f11eb97923b1d796cb342bfbc8c4dd23df59b7e54f3eea8984d426f6be6e1996ddeeeddbcbd77ba10d385eda4bb7ccbd3064f1551aaf2a358869dcfec2e160ce14152b049bfc0364767237e42f5df4ba9c2496c7b6a6dbb63bc1893bf4d7bbdaa74d0ac82c91fbeef3518d3b171a7180a03de}
\pessHexLine{95d8d80edc06892083b5afa9df0b0eeec47d73929884b6ad403369e1993a844e2e10096afb1d1599c5cc614dff9fd6622e2f730873bcd7e66afb559bb5f9e9e523a2249aaf4d4f0680de3bd3b9f3c660cb13a139845ddad94974341ad6578ab4f0b89681d1a12d110616de6e367582f11b6232f9f95eb05551e1fed1cfb675a706c041442c728cef4f9b68b90deba64bb433649ba5d40ceb311bfb0a47db33cd}
\pessHexLine{dda10a8137d0fc9f2bd13dd15e1976cef682273bd57a1cee6d79c1bb5fd3034e0fd7b9d58451b755fd4ead0fb8f4f53f9cfcacde18326541fbe031bc2b898fbf83d7df2f4ccf81d99f67cbba00efb34fda76f0bce089f3cf7621be910381d7e635db1fb52b47a3446b29660d40d0755161374448824681af34d6544cd7e565cefd077bec8e9847fa03ccce0cd24980000c5400ca290a54dc8c696152de30d5cc}
\pessHexLine{14d7a36ace3006508b17a74c2082244de2a6040207a454558de0a22b6ac798160f5bbb83f4fa2d969fb162e9ecd83d43afa7eceb4ff07df9a6e67b300c77a9e157f6c9945d5f604040155fbe816fdb79b9dbfccd22cc12cdbca4de0c75ef1fe611b8f55f7fa31dae89423d24a0f782e26bf054e29f2c98c37c123a87432cbea01ed803d89888552d6bd4cb85a9cd29b3e5cb19cf2c1ffaddce86a691d5b53076}
\pessHexLine{2f0c6aa8081a9d580fd2d473514da12fdf3462e5716b6952ead65a053e02c6ce9e045c38c67d38100458b9b07fb4816754641bf8d5fe89075544603db30ac2489d288cfcd57c446bd0d6fc4e5f6a03d5b0330755a9d2bb6de5ff7bff3ffa6e71c733dc715768a2951aedfb8af4e91902244910fb9fb1db3ffedd64261cdf0f5b88f297e29f60048fc5eab0a55c82a1acf8e58a977a5382c3c3c3bda0dc7f063b}
\pessHexLine{f68235fcff4be0855ffbc77bb22501190590a0fc7193c01dfbfd34e631eaedde812f1e9305f4f2927b884b228e8d96723fb88b705bf85851245f08e020b1c27769545a950b792617f8ccf3c3f721888e666aca797c49083a1b884d23ca735247647b43294759ec5b55303012ec316c21d44973bc87d204836463876358261fc6e30f637ca9a03c19a2516a0129f62c8634d7bb73ffa2bcebf78d2faeabe2a6ac}
\pessHexLine{9602225c27764b7d02ff994773f3823fcee574b7108f90a1b3de1f23c1089f781ef04768ff06504b0304140000000800000021005bc8b2dc940700004c1500002a000000416e616c797369732f515241434d436f6e6372657465436f7272656374696f6e53746172742e6c65616ecd58db6edc46127d9fafa87d30405a14a38bed3882268057769000b193c84e16b0304b506473c8096fee6ece58ebec5b6020}
\pessHexLine{6fb9603f60817c99be24a7ba498a9c8b6221fbb023404356779faaaecbe9eac98aba929a3ecf94ae641685b97f564929229d55e55926a326d3936c63ceb95059dc886f1a21af26938ff6ff46af5241611c4ba1d47e2c6a51c6a2d4a474888552ccb154484a2a491a13551a4a1193cae625bea25ee1246c745584ba2a7d03a8c202a832d3692174165158d7792614e98ab2528b3920a1602eb4f2a8867680d5b2}
\pessHexLine{8a9b484fa4b510036119535995a598873a5b0acab3442baa120aa910a16ad892028bf2b043f369ffa34909ddaa0e23415f3f7bf9d2ffe6fcc9d9f3b3aa8ca4d0e2c6452f79839349850dd38df44914c10f1034a5cecaf9d36c9e69652719b057e1652efe51c9f86b59cd655858e94be38e0df1b7a50ccbef07e2c944091d54356ba2227cfbb9800d9722c4ae0e1f1ef0676dc2b9889e8a5aa774cc63935824d8}
\pessHexLine{7e8239e4d4b4a4059dd0f58fff71e9644a8eb3bc57bb7bf5fec2bd574f26b5cc96a1161cb44a8aa25d16a85a44f46eb0f6dfe4a4fcb838ad0133217c9ce5c9f58fbfbbfbcec27cd3f54fff25a7556b565af1c5ebe75f3d851de66dc6265c5e617d1a2252b2aa0a06bdfee97758b557db51aa0a8412739a32a9f298be28b5ffbc8a9fbd69adc348dda8348842a5e9e245a87d7e0a547369006718972bbae06502}
\pessHexLine{710ff81f0b91d791b13c20e30763d1bdd6b26e1bbdc038abc700b8c121df777d7555143d50d06f893fac58a5d58ad6e0f7d6d44c77a8efe6b11b24326bd6e22a94e866b492305722400d6a112cc39cde155db42e5e88d7425654ccc89110be8603a9e84367963c7bd3644b2ac831309e745d1f2053c9fffb4dc1b5a8c78256a851bcfe40ff62d8e9a724de8611f2cbeaf14b414e79323d704926b9eb8b3c2bcc}
\pessHexLine{6cd54411564f3f9d74bb807f7ae55e9295c8f9f8b3ac34ef01d7ff156fc56383fda495db371643f26a5519a1750dd46dfaa5e3a320d7f42ea598d63239c6638ca44bdd2d699dee1dbaf78779bc17d3692baec7f95b570a8b0f4ed713d70ca6194b393d3981608963721c85c7ebd8b56958ce050d550129d458d9616013758fd2e4412e02fb95686b1142c9d93632f7103bab7b73dcb61c3a088ec88cb53036c6}
\pessHexLine{accda0f87dc3c84322b564891428095c2f2cb53786adf012262c0a7b6a05cd362dc9cfc3ac446df2f4249378428098e841d4e1e034d8574d6d0e1e6bbe61e52e847d5237c8ac15e89c3dfd25a26a990cbc160f99adcb77c758d328c292da9db511ede2bd527e2ecab9de1af7cbac24ab88b19d357a437198b3ce14c7944d6aa1b6644b9723ecf6e141eaf37117ace919326eba3026b7bcc7136f8e9c7378dd57}
\pessHexLine{22c75b0bbd56fdb32e69906ab0605803d8cb74e912fc902e6e12cf719c36c230271e73b76b1ccb2c68a963ec57cb144c7e4033356b48ba4a906441562efca26e6dec0a17527d06969e0dd55fbfff65e447e3e8fb2c1d99b20749ecd23de291911dd3a05573fdfe67ea0f0264b94723093a072b612bcbd0581200c9ebcb53bc09aa845d95c3c4be18069d492d4592bd2551e0a037891db5adc2209f6dd2d20a27}
\pessHexLine{b96708b36af42424c505542d512cb2e2c04bfbc220adff4d1b62d29f8feea88a05bd5b5179435886c2da54776cda8333a9e4f874bd042f70cabd4ff8e4825b7cc31d8e3fd883e3c3685490f3f74c7f27221b2face380d2e90fbb16a11c51cf314c76382d97c4b493a0ff4a0de7c308e7fb9329840728a22b8a4594c5c2bd1d1311d98271e4d2e10863fb9c3be8c1b9ada539a836808e5d3a5a53c6db5bd0f107}
\pessHexLine{bb6303f3814bc7234c4b2ddbe6dd6113dba366f8fff685a8049d71756e5af0c8a5871f6229e63df8cb96c67f6ae9f67c78ecd2a30f3112f33ede6e645ca13309da96b84137d01795ada0ae60c8623e1ea26cf6155c9941d9140297245ba19bcdc552d242ded4a7638e30d509c042bf92750faddaeda44b8c2e4f8ffeb91a1d4bce256e1731af3cba5f9bd16e3ac3b7b04b395d73f6d2800ca62c36a62cfa33cf}
\pessHexLine{504dbb07b61b9d1b137bbb921d36a5f5606e6b90b813b94367c45c66b6b47554aef54dcbb65f32a328d1ef4c5380fd713bb51325ce92a49bb4bfe8a6398ccbcd7c2e4c2b0f7228152be970276d975a95289b0bf68f0737782dc91af7785fd5f6dbdcdef8def6a44fe56e5e37c5b6bd651505cc2d83943d70bdadf2c31df2237780b551003dda165ade35723be2f1ce750f768e3cbc15f1d1ce751fef1c79dc22}
\pessHexLine{c219015f3c3c0e9f6934c597afbcebf7bfd9e7a75f68e1a12e3c247e77fdbbb96cb77d09dfde506a69ed712730cc6ad31f183d2329a7897de2d60034823f9496cd19e0b8862c6c93ed6d576792101a0df8865a6e54b6d9321b27a12d35dbab60340895aaa2b64bb9c93c4c362d45fb1b0d716f6d7f4b81d05ed6ec8f35dc9e40807e538b984bd64e40b388fb2645b940b732e869ba7e7fd49d1b226c278d5b95}
\pessHexLine{bfd8aadf853db736f6ff1f94dadb732bb576777bee1a3973985d15f2e943ef22eee8a6313a9cac1f5b659cf50b6af7ce7bc566bc5eab7d7ad11497a295b6d7ae1b03387ae6f280ac1ba5001fe5ea0ebdaaf58eb33a992230fdd9e99a96404d3f31f716bed08f9420c960e6ff424d14d69a7f0e3cb788d3835ea1c0d5f4cf7f06fc03504b030414000000080000002100090e3472ed0e0000fe2e000026000000}
\pessHexLine{416e616c797369732f515241434d436f6e637265746544697265637450686173652e6c65616ec55a5b6fdcc6157edf5f317d09488b66b46b3b68156d0059b2db2072a2486e02d4d8105c72763916975c7148edd249df02a3792b7a411fd387006d7f41dfdb7fa25fd273cecc90c3bd69ed16688c40dcb97ce7ccb9cf21c56c9e17253bc9c2b49642fa5f5e9e9cbe38cdb3a8e025bfe461cc8baff322ee895deb}
\pessHexLine{ce44c1a3f2a2e013b1dcbdf28af32d586745b85038bdde870f7fc65ef05056058f594c832ccad3544891674cf2b08812b61065c2ca84b3302aab3065001f8a0c36ccc56d5eb2321ca7dc670f3fec65e18ccb79187176f1ecea6a23e7492879af97cf79c63ad32f11a43b7411d6691ec66c8ba0d8259722aef8f37026d27a03a42dabeecc57612ae2b0e404d3c844411023387151e4d3229cb5035f5661565633}
\pessHexLine{7625a670786b89da7845c27ab6e45155a2f0d4ef4b2eb2982fd919cf247f2a32f570924ef302a43a3b0f174ce39ecce6a9988828c4ddbd9ee46590cf0969162e7f0560e59887a564832787f8dfca824b1e9df139e8e9114cf77a199c349fcd2bd20de83152a0b7612168e4db8564b96447ec5cc892dd7dffe7df32e7147e5e84701e90502119ad7099f306864ffd2b5e96229b4ab7d79b17e21684c7623e6153}
\pessHexLine{7cf876c13258a450a2bcca4af50b36cf7301bfe0ac539191e5c83247539ba4e114163d0781642ed2d5c24624273bf808c6863dc67c59f23973fc9084c54b11c10f7e8346b886e9baecf8bb6d7ba23c83731eee5c23798ae6ef4c0031012e8e86c09a737d341cb8ec9039e31a4e1c8998bb2e20b0cdebfa9d75ccc9537dd681bb077fce53517ec5233f9f7c1e96200b92e5ee8d2997529151a27eec6e600c061f}
\pessHexLine{75187b3f393c71d9e37de400eb062b72d8b4a6bf99a538cf380bba669686b27c8e62fcb63134653cc6569822f0c4866c2120768185ccc85a83bc2ac12fba469b2ce0f1f078e1be97fd2a31dc8669c5a51964776fffc0943a19c28a0632c147bd98e0872b5a1746aea24438713cf8061154603d5246a1c68ed44287bc5031be8b61d7e740d7d0363275fd292fcfe5f88c1d0e090f10950481eb636582ec830f98}
\pessHexLine{f33333aa010c91a1fedd3822add683932e05979435ae819084e4c4f22cadd92be4df33fc783a1610b3de1773f517c3ed4963a566899925be659647017a82656687aeb769b8bf7978e06e477a64cfad99b3a1b336d1df3631d889f768dbb6c7db269e683c603b78c38bdc0363f2411b55c4cf5f7a776fffa89ecf3e055127c2d33657a5a5792c73d81190112a240498e571c06f6034484b8606e9ad8d925d7ae3}
\pessHexLine{3c4f7998a19a82548e59b21801c8b80e2248f8922564c8ca448f3ffea49de037ad376c3328da41e6f22af1f8cd6825368899d00e8bb605de57d673ee4721e476e72c9f41a9c24eddce1672924b6e3cb88ffb0ed7c3052107da0d159953743c76cade34669c72f0591143e685119ad283631a00793cad62b07fdae4f325d4507a41460b2484f06c5a2607b97982e924bc856a2b8e0bcabdf80061fe4abce1773f}
\pessHexLine{fc3456a459954dd044c7168d8f593ee3d3d000105be71833b283b12fd5f686d716420d2d08e86b7aced8b8c58ac2342283d022604336f8267bd0e14b032a25d13a2ff32ef27995523933a2fd013ba69d836f1437b889cca94ac19002fc032635cf6590f2092420c4f7cb22cc24da99834b6119ee0c20474dd818330b50851da214b7a2ac5d4d073974cca129e440245f0400c87cdff5653d9be995201158db08}
\pessHexLine{0569e0ca9407f8070c3229ed9c6264daeba11d45798cd25505e167bcb66a42ff14e71c3208972c4c6b3dcd232404786ac1d150afe9cad398a8de758d7bae79ad51e5c101d5665bcb6c2a7a7d9141a6fba22ab59d3f76355a02453402022f7e3887e23566d73ef2a3e76f70724bd94deb2c63869dc074850a021ae076b23c7fa6e1c0a0c98a8105437a5e90da910343fac6260d378b1417504a73b4c5b91d6c80}
\pessHexLine{406023219d2dad05370df1cd2c396b720143baf1c1d0aee10f662c80bcfbf1ef373ed40a071f794850f38aec3599eaeec77f283b907955406e7696680c54f63f0de1ba65851fac719f63696d99449fd88392eadf7f61bfce44a96b5e67526568c29fb04e5d60f62dfdbe8f298f39879eb3f4079e83b5d37af0523c05227b8da4ab8c6e00fea7d96bbc0b40707034d3046a821948b4c8d992d5a020f8098786f4}
\pessHexLine{0c161d83ae316cfdeb9f2ab2144bdc0245ebb43829a68ae562af23c2b10abfdf2a4f11622decce530f374ed66a12592a9684a61847e52bbe357e426c239690e7a5092dc0f01cac94c72ad423a4b5a5c62df59e5b30fe85baa8d99056d77267b2dc30568f5825e1aed5cad7865247044528ef7b6f1d0ce05f9fc4af4c988a7ec8b5baae365eeea20fe0561a5d1873413bb5d6a808e081cf1c7a1421318ae314b8}
\pessHexLine{88ab08ccf1e68ffe5192676f73132c9bef5942d4db6b3ae2fa693e859b73fa329c4eb91ab28fa0426d73443a836dffebdea35a21819c43f94e6eddd0d745b75af0222caea1fae275735b2e20b03d23cd28bb654d4d4d53570868054fdc4b553f5dc797a811f069d79f8573860aad5159a6ee86e9bb1ffe5abb544f9fb149984adeb8aecee5165feaf11212cd2d2f308f276136e59a9186c775168eeebeff49b3}
\pessHexLine{311610f302176cff0aaa81610028c582bdba7bfb7b657e24a0910edd2139e0de87b4380a5709c1084a20b04f4a9588a925436a4ac1d0772cc3fb229af424a5df1200486e5d27661d26eae12a4fcaacf03f738400f57aef313056b69424fa1ed16a970ddb5f75b7f082898f49a0e0f384d196c500825b6babf6456c8f8fb069f790bd6cdb71ba6d37439dc3c294cf780641091b76c40ef54b1e022d0f96ca5240}
\pessHexLine{2a78481910ac9ec7d870e210b218072ba999ee1a61b200e831399f447ff42039446915636052b18f61c294d4f8336e434e1e4479411c39b7f7fabb7127151d50d8b7437a7e9e8a3973f04c5f63f7d1a1e48c85c07e8e07c0b7abae41b8da82ef0d1fcd2102fae758e954858f264b83ddb9a83d8ac4ac0f4f300569872d77dd0e4cb760680722b674fdfef63a1171eea91341a3b7a6b2b32efb9babc806b22d28}
\pessHexLine{dfb7629c13b2aab0882e32f2ffaf260b9cbdb1d9d213425f15ff8b92d190c8f372056ca540d50b27221332696b5b4bfc4d994b6062ad16250dec5fba5024220f3b020920e64a8b890c72d9564de4252682714e17533c048a2c98ab06baddb15287ea963bb0cc433d74da3781528a2968105bb10e569fe48b55d05d6c4e8a7c46be660e88b777470955e9b6d8aba5a5f18e1b99775a5b0513c342cb5f4d155a0d}
\pessHexLine{ab4d2cc2b51b8a4ea7f0b94fabc0ad3919692ad1eb3b8ab45a642b010b03232f3c344fcfd4351b256fe7fd7b8585076ee53418e24987cc64fda967c2b1851a0c1d31a194bc2258cc3fd9bb944a8e89f1743dc7fb97b9ea245845aef3c638d63f541bb876afe916dfeeac33a4aa66742599e6c68f9d2ded22ba12592ce8de46a89b1bc6a089145e03a93d827105c30445f5ce6190a2e562baf7e160c32550666e}
\pessHexLine{85c043d5eac0261e7a7800f51e15eb2d403e976d6e683255373118eb6a7a5da6a93649415dc8428b475c5f22c3472a839868b7c921696e2d76281371aa4c9d9b4e0cc96ca427d5c9806ffb18223b512d2ea2a943fb769283bd480ed6490e5a925a4248f39e0c733f1f26b25869cf044bfb40ae8e78eab49612d3588b1c83cebd8236d46e3650c3425987d5addc042d1f5ad96e63b5636a710ed905e5127a43e9}
\pessHexLine{c7628aa3ce8606a56bb3d61e680c6c12945e36346585fedde911e23a6f9d5ea0968e5a54ad737b2959fdbefc35cf9837574cfe39358eadc5c7562bd0de67a4fb4e0edbfd67d9fdf518a8f68f1b4afbc35a2009396b532f6d32a0ee85459fc7ed781041510f1e5b899040f289ff6956f2292f7c9357aeaa595b21a2de869b703bb0ccbae1c0ca6654718eeee790a194e1356f5be0c65086cdc80aa8f2787c65ad}
\pessHexLine{e70304f0a894b00d6f834db02682abc83d4e55e74564d87951fd6658423d6f77d4655882008011230f9d5af5f1371e448fc6453eb74713d900eb6c426e20e7a9283d92e38b505e7b17f859c5491441a0f2b3b0fc0c6e6e746624a2890708dd9455d5cc0a887439bf19d90a4e6ee9d57ed783942a57a2b97168133ef565a1c93160ba8d29342531c5178a211002508ac5028e96dc8edceeafd67827e4789bcce8}
\pessHexLine{ee879f66e112725904f77f746e381c6a11fea83e3e6c0ac679d5c8df98b571d1940700a03bf7be6f11d5178b7b2e236d3a7d9f4b09fea7b3c436f7c3b3cf9b44945c375118d85ff062bf264a83a68959a2556fa637d5ad434541375914213c960e2b56b549758da7caada02c2aee3dcdf3d4c7a720cce2eeeb44656a4d95f98eb5f4869ab3add9f7ab1c55d1b58ed3332e81343daba5d7e5783bc35d79ed60d4}
\pessHexLine{d12bb169e5acf5ed1ad3c6de5da779b7856755c7e674dbd456a1db5d76c3cbd2d717f41d906634c0059e1e028e3abf91b81a208d8232036265a4c1bbdd33133f0aaa52946436659adac40f475b14b6c572ac7dfa364ead126ebd9a6aebff6d92b5d3daeeba6afb59eedefec92c1cd62b69883ed629aaa8cc8b660cae16eae509b7b2d5fa6b083bf8efff9ac0142beb3328d1ddaf0bf86e16d13df8c84a1fba2c}
\pessHexLine{f592c28c36172bdddc6cc4d26b70db06e5a81d2425c46232a1ef732abce3a2d5d2db097ee3c38ec45dcd8704a1cf438ee4047493a3fb1eba14c0b93d8b26452aab27baed1bc60a0fd0b444d370c116703f6598b4a044e631c37c2364af69a0c210e4ae904102c6d765609a713e835b53cc7e5960431db6f282faa4eacb9b4e1f54113d0f17a029e620b4fefae7d5e7fc3760c1486da45b9fd8fac6cf001dca4a}
\pessHexLine{9f13b94beaac2297b050371b5fe3f99b3680eaa7fa0d2113899a46aafbee3d53bddbce802e7b8deee036af31d63e5f6c59d89f0e0944bb14dadcdac9ab4c4cf26286c6a4bc7febb90330b2228430eefbbd46fc1084a8a72ab5889bcf311ca9dbd0746134b1c5f541df85e0d207a6adaf30d8ea3b24fa5c4e4289f2a4ffa0ad3107bf78d09499073f1f1c0c3e7ae08cb1a53c3880047df7bbbf19ddac8081144a}
\pessHexLine{fcee16dfd014b11c36be700a9a1ff3541e388f1e3883079b6e38070317a74e95a6c00875b908c1a14a2bfa78f30d84380a72c0c5c1b86169e01ef4efff78e5fd3ac52a5940e5b5abc82219be5f75155b29ef7ac420ba21b1de6a4436c1412da41e99698d11715d437bdb3f9c509d95ee2e8fbe52d34a3275b19ab16f246ddf8d355fd0ec6068c508f666cd66660b167e3bb73a64f82ef4ef6d4a32f39a02e61d}
\pessHexLine{d043fb6119a5611881c80bece2fff77cf2fd1f504b030414000000080000002100212f2f86750500002a0d000027000000416e616c797369732f515241434d436f6e63726574654469726563745072656669782e6c65616e8d57cd6edb4610bef329a68720a4cdd0b68a5e9ce8e0c8095a20759c3848800631b12257d222e42ebbbbd48fd39e5a04cdb545d1632e01da3e47df444fd2995d52a46c2bad619bd6}
\pessHexLine{ecfc7c33f3cd2c2dca4a690b2792152b234cf2ecf9c9e8db919299e6969fb355a1581e88cf29bd6485c899e5af94de689e3fbab8485eb071e1a4179ce96c160407f7be80b3bae45a64ac00218515687bc5ac5012d404ec8c432e34cfec3de34ca0d22aaf330b634661e1de412059c94dc532ee636c213975b6e79a4fc4320854c5256c9d3b40705b86b0332378ce8dc86bfe9895a25879a79bc4ceb59a6a5676}
\pessHexLine{82673593b62ee1424c25cf7b2aded017e2d19267b5cbd97f7ece85cc392236dca6aa7227255b7e8d8776cc993570f4d5217d05814484aaac6aeb3231982d2a07c19c69e124ef160694816378228c85f5cfbfff08e1083f9e33c4809969034e2382f00ac5a3e4825b2be4d44441c0c663cde770aa4a26241c0fe11b8981bc3efcf3079ce4b9e6c6c0a8d55c90d202737c25723b83115c41c2972cb34120a4b14c}
\pessHexLine{62938ee14c495e56760561e3791491ddfae35ffefb301eafa0961355e470aeaaba7074b80f9532c88fb9b0abf5c7bf63a778c6bfe35a257802290afd7710545accb15b441fa5790919d3799a3769c06321edaae209497b18865d2c9fe2de28613ec30b71c509e278150018647410e47c029ac9b7e8aff500eb0f3f917308774470694e844406e4a8f2e8fb5acc138b5e0c842846b24d35847db0a32831abb2c4}
\pessHexLine{5eb4a950cc748ec3122e7ba1d133840ece08965182e7c36532a0e7fe56127bcbe488a404444f8ace6d2d9d75287c7d76a78091b006006113ce03041179c74341bf0fb62bb7fee54f67739bd5a0b3ba73a3ded8634419e38f6b6b0b7641ec4a2b47ebc3070bc7b3b63b3336e730a38f2111315d5c63221c4278c66c7285bc49713ed20891a39d3fec4e70ee26f81b66dbd4757c43d7e4b1656dd8e1216922f9dd}
\pessHexLine{2db81566c5f374222c01f67bec54945c1aa25a57dbf5874f83cbed6c0a6e7db66eb0e8a8118eeb7c8a8f66dc1efa4fbd79f35a6e68172629b89cdad9be6aff6aeb44e57643dfab3ba2e89c7783d8c8ba68f741957cca5a570ee513aad1d1bedcf7da89f1fe361974eebc68d15b16b209d1f9c52b2173bcd95d321cb94f30d8db41560a79cd361dab5ae606695770e73b85210c2e43041ded9877fad20b78dd9b}
\pessHexLine{cb378d389b3139e508201c5cca6df36878abd79e3f33530b0807c7b89323af3a1ceca11faa129d1317d132c5f55ec6955aa4a6ceb2bb6fa00dee19ebc85cd645ca8c511924891fad2637579e06c7e0b2d715caaeb52c78ea1f138b2621a16db712a9e02890456a7831697a1461f5a26be5ebf7dc553e24cce8ec764c1b4e5008d24414f4d0623ac3acb00639cf448eae1a66f9958b4295d3ad46dc6eaeb3ada6}
\pessHexLine{912ca2d84889669749da8eedc54c86a1dcff922022a0c4585e4198e0756967781f8a0c3f640a271ec287c2bee459a2260811edfacdc535f8e0875de639de518831249e7b1c47886882c6330c7d3c443ce1dbe3210a0ffb897ede292e12462f05baef77709bdfc14ebf395ebc90fa420abaca9fe26dfe6e53c866f337c501eff8a8efca59521dfe87e160cb70b30c7d0391d49adecc763752ec68a5bf7cf0b6a8}
\pessHexLine{b96985b07eff2bf86ec1022d9057d06838e3e1b54e8ac64bb391c503a4239a11731f7b510f893ff4971eed54edb8ddf0b08fd8858a124ed7ab8fee6cf4a6d4d76184e2a0cf29ba2651bb29ef4de53b5bcafdb71150b258c16b8f296ec3c58da7b8a1be43163fadfc93de444f36046b55da53bf76a5ca52225b8f5c87517c9bf8a811df2023ea77be6e19811d668328c608295dc5312d08cdf1a59f3f7911afdf}
\pessHexLine{ffe6ff3efdc6f278e69d77efd6be5c294e20b8e6b62d8d6fa8942abfa6c264ee76dc9b20e032a79ffffa87e25f504b030414000000080000002100d0184fb52d0d0000022900001f000000416e616c797369732f515241434d436f6e6372657465447261772e6c65616edd1a4d6fdcc6f5bebf627a3229af685970db44f626b022190d2a271b4b45810a6b66969c1547e272187eec878200411b04ce2d2852f4}
\pessHexLine{542487008981dc7b4feffe11fa257defcd0c3f76b9921c073dd44eac21e7cdfb9af74dc969aab2823d4e78bccc65ee7df4ecf17b4fdf53499089429cf0712c7ab20b64c8c3508407199ff77af7b67fc39e95091bab2262b4cb42d860e38c2741247256e632396345249858c8bcc087c0906005d2b893f7d24c4e05cba598893e0b785a9499081950c9449eb350042a1459de673c09594ac459ccc722867fe71e}
\pessHexLine{dbbed74bf854e4290f041b1e1e1fb705d17caa54242c0fe047c8f6e5d987a9c878a1b25c6f1c882417fbd22c1ec7672a9345343d024186991af3b18c91f7007016998ad947254f8a72faa7444e54363d56f14c641ad3ba0ef52be4821d0b9e05d1e14204652155c28672a68ac741805222e3404b4dbc0319e02ecf96bd5e0298d4342d49532c17b4d3ebcd7826e98d33cf99cad91e3b02fed8d517ff709913c2}
\pessHexLine{a35e45b80cafbefa7e9e7bb148ce8a085eaa0b7839e631dc8f084f041c031ce1002809b7d7e3e3712666f515ed0d58a5c88a2f6fca2f04d3a4430654d4853d3896c59f6508b6000781392f2fa77715fd70bd5c5e0a0b271310aa82acf84358bdb28011cfa30f41bd91e0618b1bbc290f778f14a8cf692024c640d28a17fda2d70bc50424e3592e6a8ca82ac0db63ecfeceee832da7458f0ededd75efb6a91acb}
\pessHexLine{bc2d6116f6d0c4671cf42993bc40cdb371ac828b0fc45f44a68009b370f6f1ed31e8098eba28eed5b73f8e97ac4c262a06c3b5bb0f59aa7259c8992c9657dfbe5cc79eaaf403b8d0695a2c11bb5d3aef23b3962d8d1efedbe9d734862a2d638e17bd4204e95484ac99f0f4f01320e054f6d2320ad70380c183ada65448359bc4ab987221e87a37623a1605068f5cdf223852bc3c012788d1f6c1b59c0f5372a9}
\pessHexLine{a684ec3fff644d815d7dcf539ed209f2a97c2345b847a2b21940b39241f4734ed890bdfac63ade6bb3148b8205287e37298080009a10d286e46d760088316725407bc49d913400912ec4d2ba03a33f4e0686fe4ce4322c05f0e0e82b5d5305421d2e7850201623adb3fb3c442d006f2a1353d4849fab1282f48a3e9c055ae1356ad0bc8fc91f7ffe09c0bdfb575f7d073f76d9d58b1f58c534c39d41eb711775}
\pessHexLine{a8cfa3ac2dc60da3ae3717f22c2a98932bc8338ba5cb066c07d53d5ec2499ea670cb46c17e5ea694f27cf8eb4c00e3251bbcc32e89a1cb357e2e5becc03e8af2f3bfc111214fc0d1e8925833be55df1dbd15a44f30475ff3e75f620cf06bd2731621f1e8d25cbbd1ae0f1b80daeda6a5b176d841755aff6d5ea23d0dd8f471b88adad9edfd6a1ea61ca29ed6785eeadcb5d928d9c09ad94ddee6115e2336087d}
\pessHexLine{83f3b1b9ebc9fc18eed3ad2e328801850c48bbd99c9d1af67cb1482171f66b26fb6b69dec35bd070a35e755f7a03d8c20544fc228314284224a592b38cdd8715302c1660c7b01c2ffd80e720648421f1b6fcb3470fdf81da679ab2d368b4ae74a4ef970906924f5fbd04c427cb547cc64e9fc0b5c38abd7a39624e6a42ceab97e06c87ec093c02ecd5977fc7f225b50e92aeeaf8107e5cbdf811e0e72e8332c1}
\pessHexLine{421cde358b279dba25665502d29db615f94c9ceb0a854efbe213f0a669ffeacbaf81d95c145805f860927e285195e351e57c8dfd58e021d8d1663d677e4bb3509110dba8b4faed04de3e316f8d2a453f9af453e3f93e54378938eb502fd5917ea06228f02858cf004d553fcd6039d3f553a390810d8499af6de83014cac944642229f4e1efe655807a0d1f28e07e8cebe85277a32175466c383fab7cef17a3d0}
\pessHexLine{56613d78bd32dabbfae25feebdf5a2852ce6e69c16f119962cc5414361ce0c907eef82da9c39ad343e1d96fca90af1ca0b56e9d8a281a2114f9b43db068deb25bc783cce1fed3e6fd7643aed32f6012fbcb8f0d504ed0eff852401d4c02dcff835f83a4cc260c21ad7cf453c61be6b798b480d430e3dc7becc8a28e44b2fcd54588244a854c84b7b83c0a34b0205061ef54343bb78060b484a226beb0a24ae08}
\pessHexLine{7417c6fe9802be55fb6d2a557b35cc0824c85f33ca9e9ee7560e0b1b0574783966aa3c525097aca0d2a61178432801b3d0dddab4ff4cef53f4f1b5e1e800c3d969655723d345466ecf6eeaf0a31daaafedbb8f61c443f3f065725e9d09d69dded4efe88a43e3ec5a6655b7056f58f1833cc3caef3716b5062dca480a213538435a6f3975296ed06e72353282f1ba1118f4bfc00e42625c17519d96a0df92b563}
\pessHexLine{c4468e3ae15c3415acf72d9777886b4f5b0f1d999631e2c01ffa98cfec3dd406e7004428673e98ffd55f3f2727bdae29024fddedb1d5a831be83038b6d760269642a784e63061a5750a92042103ea159457b4401db63cc6cac50b41bcb99e8018284261249391519a646362ec33351e41e110869da0187267221706e21b31c8581ba405baf2452609cd8f4d31168d3b635412a1eb6ebb49472b81b09e7e35c81}
\pessHexLine{54384010218d3e5ac5b7a9c73e3dd056fd19aa6d5230add63df40f764065c17af18d80ef27e70855263a89c323a6738aae93029b00c4b31188760db6198f2535d72f3e67b24fe79984a0ae39912b55b4e652ba8d52da3190ae41b8d25044b4de7904c53d3c1cfc111e9aae016e74001bafbe4145bcfa061e77b70e0c268c8cfb7451b0774dcf4f1e6c8e9c60ddb5b54261cd3d01300733c012e5c1cedbbfdb1a}
\pessHexLine{3edfdd5a058273275bc0b541bc4f49e6b6e101896e39bbb47e1eaee1bed78a0ee65ae1669ea2a5029d3f80984f21b52560a273a8d7ccf8ea481707277b03b40fa7ddae63ef7753d9e27aba72b68542d53539539e5d88f03d083f857ecde975b3e57ccda2e492f1aaf0273dd83e1623e7f00695d878fc5b53b8fc1eee47c7dcaa93d9d8437656c237d73808912284edc1cdbb43e6600d49638f1511f7a868a761}
\pessHexLine{88ee2182ba5930a74bdcddd474199819c2748d03d2e614e08dfbffaa0629511ca3c6b2ad543bbc28d9acd663ab8f30a07d5e1438a9c216c0c7667d4480b14c38361836eb9b567dc2650c211c93c704822baa6536aaf89935f899fdaff9c9055844d8666848116b48170be9ab4e56f4fe9a48e4ea6c0978591dbc2c5aa09353e1bc6ed4f7efbdd590cee4514ca2c060238fae65cdbaaa64cefd2af07417e2d1b0}
\pessHexLine{a511f48f8827670292f84695371bba294f96359d7b6fc121db84ea798466256f19d7a06a542b3fd06309cf236eb0f98ff211e3c05fd9188a90ae6ce98194cd3a2add06b13c36e9b222f2c8aa52b70a892a7c901011d4da220a4f25caba680fbb6cd8e96cc17ffea9fa3ce00558f6403c58734fe378d88f2decd53e685cad96f8da5e1cbf22c40263ffc81ca93b0747df29c42f0e7d38d059188babd8761a5388}
\pessHexLine{146357c5ffeb726fc375c3604cb882d2064a535ba5905f02262810578a84eac411dd0825af0d71ab02a5184793e79b835d7da55a21285293ad5a29c666779ba3935a3358e4bc580bc01722b5ec1c69991b15dadc6d5d2a721ec9a2c3a036e78ebae7bf7af137c6fb869633ef1f015b4e4ba3701b8c0ff44cb46914d86a76183173de7e5b4b7c7f67a7735ce420b78b16176001a4ed86757527766b73ebb6a691}
\pessHexLine{ba4d0ec9d6f8197d9e82a65864e6cb98e974527dc85a8c6b1edb25a54195f329166c9da63668bfb5e75b97d472245df64a1b46f18f09878ed349610fcb591a2d0c56212cb51a84e2598578351037851233fd59a632c6a63a68e8f7036ba9044dafbe34f6ab9a716b465a87ab55945331f511eda8820a1b0919b8ed239d510b075edea81102516e0afbd64056a20d3b25db368ae8d38355c1a891f9682823d979}
\pessHexLine{edf64e94a09990a8d8c8d0e2fcdad04e0ea70fb883fae1dc356dfea679dacad7b2e614b031a86c17a9f4c900eca7d5ea37ecbf7b0b5901b91a19d2e9fc6e60126fbb70b4b7df2e0d51c42a7c5516619bcbaa81d48e42baf25157d92476376a64b54a31f85b1f30a0bac29ed0e9a850aa9209a0a053c4a6b04ed6558c4730dbc00092e694c98cda6952059566528d964edcdbc35267e8de92421fe72234c94ad5}
\pessHexLine{bc7e5013585618f7ddd7e4d7f682b6a0841a59cf431ed7fd4b6a7fdd01cad24064859c40ab03ef35861040b2a94ce8972158a10a1e6f9b26b5175097070d653522c1194b82930d09613f5232c0696f109721d47dfa174252954045821d8cc532818b5138e9641f0f3f7ec82046850ac0a1e4624b29e2900ee611cfd077a1022bf32093108be62abb6064e1ada988fedaffff3d18f995c622b79b7118e0d69cc3}
\pessHexLine{59f99d0a139adc6bc61f1d9df8062437b7e79bc8b7baf6db75ea430dd185ae6ae3d2371f0eeb61452349ea4c773aecb7698f1eea2f11963612c253f5fcbaad0b8881297efb14e0f4a235116cc3dd1c994d6c457bb231f35d1f029e8963f8f0aeaf7ba69b790720dd7c22df8dce42179b6adeea33abf1160a0ae1019b5580b1cd6aa2b2a99fd86f6d5a2be502611b6364ead1f0839f4f922209f39562a76e673b}
\pessHexLine{720a9610743e11544500e6466e349d33fea809682d3a9dc4f51eb2b7da667764b44a498d4f2ba8afaa87395712bf900dd81b8ef1825ad6ab2fbfd668cd00cfd7c30427589b3c8e1a2384d689a94a14ed99df42e8b52be2c60010c7171b6680c12d867d15d3ebd9ad2a8bd74ae29e4842fc7fd3af05fe17504b030414000000080000002100756c3aed66080000a31c000026000000416e616c797369732f5152}
\pessHexLine{41434d436f6e637265746544726177486973746f72792e6c65616ecd59cd6ee3c811bef3292aa7256769ced8d90488010591ed356681ccae2c1b5860078ad0225b166d8ae4904d59f264811c8220e760831cf79a7d8edcf721e6495255ddcd1ffd58f24c16c8006337bbabebafbfaaae2ec7f33c2b14f45391accab80cae86fdf337e7591a1652c9c10ce742915c14e2c1715e1efd0ade485156858ca09cd1b6}
\pessHexLine{08174a1fd44cc605c8a50815e03e11a74421e679227d10694404308d5186938b42a5b280528a229c211b5148c85209b3b85459b10ae00669f5de0862250ba1e22c051587f75295502ab172c442c489982412540621b2b8952c426b209732ac78532ed42c80a3974e2ae6b2cc452861f0e5f575d74832eeb516ee38592e53e82cdfb01c9e224ad8e92018ca328e2a7929e671b2d29c2e645acab3d80cfac96d56}
\pessHexLine{c46a36ff235277676e442ee19a7d725645b752394e29d538cbd98eb958bec6353591025d70f29b57f46f8d6028c30b99ab19fc1a971d27450db3795e2956bf9421d139ce421431cfbcefc3199cc2cd2a97dfc3dbcb38553882fea8199fe1f842867144f45fbee3b5f6f7d9c871223945d9396bef4e915f1f3efced1f70e6e1f07d8a3f3efcf59fdff31493f4216d3ece207500fe0caffc31f47e0faec75fe3cf}
\pessHexLine{8f7dc5df5350c1b16fb9d3d789e73878cc5921e7a070723cc7932754819ba32cf26adf5bd3c3355aa046c81f485ba273693f0d724891a896e2f5ec826b28739c44b54f7b30592187388d2af625ce3de0c9b1d28fb2c850671620f23c5941221ec6f2dd389b8ee53247e7f3123a16e92e795cc6f31c718fa46f37b011a068b3cf37eaf839469d9d33da8e5876598521ea12cf7e61052668f91605acbc304b6f8b}
\pessHexLine{7e710b79d01238ad52b95420f8632616125e93276b621709c09e9d6b61e1d1f95b3e9aa6a4a94b3a5be1979ee7a1bdb515e20033465095717a0bafdb21706501faf66bf91d1de1958174362965b1903a1e35b8302ae08a4165606674d6f3fff9174ff55027f213af70a2f81ab3d7420e457a5f0609650f4fdb7347f6582ce67067a6978cfc3b7f89263658d7b9720ded9b0a75f0dd3521f76050645150a6516f}
\pessHexLine{af82790df69d506a80d4825147a4ff24a85a601ab54fe4a184ac24d7623ed647e39ee3e7401498c0f12e288129bc668b1b8a1c93d1299c0738ea7df1e22cc9c2fbebf85122297af59197aea55278fc34a1e8b650c681ee1a3d3a5d4c26855c0065f4122159678f9ece5acd817fa353afdb8fa24296259c232a6f347ef8723477ca0650b6ed63e4aca1ae8609df40df6645a457020d87e608ed65744d52073351}
\pessHexLine{ca20a79f700e8fa0cd0d1622f1181f3bb7140801d445cb158cc3428ac85c6ac84b3bda7df4354b0f8417c4e57536977b38b332e3302b0a0a67524ab3b27ceeb4760ddc696b83f62eae3bae75af4e7b0858abdb63cdb206bb2e53d609f0202cc4ab749a2551f7c4f803d77439b11e7d637dc6a690a955d1258bc615decce07e95e2ed6bf08a6e1d5a24d964331c19d36a780c091ee8f02ac1ed0fe5698f119ce1}
\pessHexLine{8059304812641dc9308b24996094c0bb3f5b6051e5decb9591b8eff43c53633d813bebf29df8db72ec03add03a0a8d735a60dc0b44cdbc01a331ba01dd5ec91dc8190db622af9644973864016527e3e4761a36ce6ee5e18f3ff33af57751b401542361d882b4ada077d27e64faeeaae29b4fffa3b33a074921918f8c06cf0c16bb0f29ae111832ba88b9e812f84018d8b5ee267d8ac898d8dafdbd6d10212807}
\pessHexLine{ba2ed6f78dd6e6978ad1e7e453f2a036a4eb687c4204850ef2c6fc56b06b3706551a2f6adb3da3898e4254644fb8d48c295cea036842d631151cc2ff9efcf4f7bfc0c237dc17bdab4aa4aa9af7d193f1149f44745a9aef6512e76c135aa551349468a65c06c4e95b34ef5997d2461ef06051231e015d4db074b0eaf3944ee39f982c3e254f1a277d7ac663d7df99fc7940c2da1a7d980cf605a0d6e4ff2e0877}
\pessHexLine{64935d89b0d69ff519f60ecdb5359a36b0544c93cee57fc34d09aa12dfc0007efea1552ceab68548ce45ce89839ed458a11651b7f0736f5efcfc03fefae2d5ef7efb62f0a793176f9a12143d86456ba5fb1fdb64d84a922bd9ae4ae760e951c813194b9b136a49d2bae6fd8d7d19b95da1ee5cf77fe6325554a7eb92786b25ecb53367c794966e4dbea4dcc87e7b3247da945623b3b7a30a4082c050197cb180}
\pessHexLine{b6fa5e70ecd045ace87d64180661962471495ad68ffb12430f962b7e93e25eb627cd52e99b05ddb7a019fb02271587adf26ce34c2cd557e8420b72a2fff0e3bfdd1670c639ea1d045e90cacf3efcf853b7703830164ca473941a27d8b7e19a3bbc6ed684fd9ea54cb2cbb954b298d73de532f6551e1cfb7970e219d4cd6c35b0016d0d1af304b335fe0de1f86920d54fdbba8973d87301c14aaa26d9ad3d42eb}
\pessHexLine{e6f5c8d8f0afd1bcee20d9328d9879c60511b54413f603cefafa93bcf0f2e888db9d79914dc4244e62b5a27136e5a6a94812c86571a45b9f18a415055d9a3da0bba75800aa8c9b9e94dd1cfdcec92a15a2a34b1f414b09bbd3830d5baee3a6a8bd26cc39b4eada8d03e9f864f6b43b5b87c2d653630a66c1091e7ccf20cbc605bee1936dfbaf6af91f55c91a050f2e56fdb63e235be7503704e5af351a0f0394}
\pessHexLine{5bc3c0366ab63efcb97d33a6b601de2d0ff0b6fbf21d8150a445ad503c55fbba67bb72b18175b7a946a6312a0f45396df03a2c96ba2fb7a4a8f68cb2077616b5796893319e862367a39f58c7f2183dd5f4164d679116bb22d76c218e211659e5c117c5de87b3f6c2f1cebb82dbd9ed8755d3ba1d6ddc1587b66177d672a3e75d3930ccb9c3f6cc6b870138e3cee01f36dec1da6feba0b1b748e702daebdce672}
\pessHexLine{6237e33dc21a374ac8771535857686c1eeb759bba97ce9a1356b4c3f23ae3ce2857026d25b59ff1d60df53fd7f656ef3d2af23ed126ce274773efe3f5d6e230de3523b84a5526cee8de3167dbb253ff43b78b45d7843ed487cede2ff3d7f94fb2f504b0304140000000800000021006f36d62530090000be1c000025000000416e616c797369732f515241434d436f6e6372657465457861637453657475702e}
\pessHexLine{6c65616eb559dd8ee34815becf53147776c7e3251123a440180dad198160d8a67ba4bd684556c5ae24456c97b7aad2495890b858ad863b405a78817d07b88637e927e19c53e5bf6ea7ff16461ac5769d3affe73ba7aa6551296dd9db92e747234dfcdbcbb7e71fce55996a61c5e73a135a64e7bcb23b2d46a3cf5efd809dab5d6945c652551aab77a995aa646ac578c9c481a796a58e3a6395bc519669b56799}
\pessHexLine{d422b5f991adb42a98b466b4042e19d088725708cd9149c47646966b663702384963e9454b01ac33b61547c30ca81ab3579f8d4a5e0853f154b08b7757577da5dfa11657c2eeaad14855a26417a8c7db3415c6b01ea5b72bfb42e9cc38da5f826d6ba17f217896cb525c6859707d1c8d8cb089aac8d6821f6059dba5e0d6b0c9eb1fe2bfd1a804a6aaa876962f73c18c20c78c46959637dc0a9689150327a81b}
\pessHexLine{a1df9568956141c566ec428b8a830e213cff1a8c66b75f7fc76ebff99b7b09f0ed3fff601fb8d986f870fbf5b723c6fec0ae176cfe33165c2fa249481fb6b3d9d6c03778612c17966da465b339cb95daee2a56b16db3a285a1a53bea00896968d48e480a6ed30db28a276c2fed86d6511c582b5003e4154f9acf4615821d48b56d740867b3ce7a003c2364351dd3d7e9781ab6fe81a82b2d8a5aa9447c79d73f}
\pessHexLine{01d8d7fa08fce5b80e5811c693f9d6c42b995ba13ff08a05ab5dc9b6a456d03a04c8c2b8a8975badc3104d5f1e81bf2c339fe120dc3b008c9739d9becae9152b01b80385dcd41130b2a8982a21e5affb0a466441ab5b82bb23b959d0b6941b4c8c9e8eeca73f71b24efa6aaff49605fb8e7bbe05771d9a77973d4ff35f305c0171e5e2c040ca011d4c6e9edefef93b901b9b5d111bf97b31fe7178068ecf45b9}
\pessHexLine{b69bf1e4fbbb71c36f40249ad7a4b2b396d4f0397ddad7e46aa78df3f36fb88d8b5d9e985d9a3a8f43c2aef969d75ae5ea10aa815dd92cfea885c08cc2ba746e756eb43102d460cad9ebede2cd709ecd6dec05d49e228373129937e1eaa1000472030bb79ffec4f8eda74fb989ec358f278b37732a3e1e4f6b9d18f220c1175a65f1cad8f0d90aa2125eb56e1873d3c2c19d4036a1dc6448d6c6d21bb781c442}
\pessHexLine{9e1b240896470a5fd8a5b01cf801056c2585387c46fe1b78aa37b0eb0d5f84f5365736c0af875105241359e3bff4328552a3a8eb6fa82651d1e873c27c2244f746a81b268edeb3ebdb6ffed2cd09220227fb9c01044b3027909a5715c8c4b0523158adc82878712db3c745143507b95a256b61dfe5a27883ec5083182c809d23ec27a2aed9c74a7f76ba9b80a3470ef22b57e9e8f9a76080df459d18f75083ee}
\pessHexLine{aeecb1ab0ef519cf6de2f652770888389e44f5e274ec16a763b782ada2ae4d6f36b588472d7720577baa46af7900b92c0ef5bb5fbe5b8c9d74f11451db9e220f47f084a6e36f1f341643a8022e34c00b069e1b9140a897423f05b9b1e011b383033cd147671722c1a02958d20e100e18fe0320c5a12de574c3cbb560c105af84feb9d47693f163dcd7ee23cd31010d71bf1247e01fa2800e63c661cae8a1fbe1}
\pessHexLine{3ebabb627d54d0a266e6c1e3c88e5decc0727b9447d42da3a66e646984b60d7f886a95c368d4bcfefb9fbe087da95391c9f2770037b77fff97ebd65893a8566244beeaefeaafab150695251014c0b7d095e9d3daf3ac5f8d0283d54b5b440ba887e0f408db14a8c0c906c5e2c8fe8a7da489da6aee75c691dce080cca46158e05c431061d8335be6baa5a1993b576bae219e854c47b08e83f9c0dcceb0f33388}
\pessHexLine{0da97ba4f9bc4e78d421a13d8f3ac025b4d940947d7b73491b1d7c078759635fcf167561b7b3004e22afcf1a82f1f4ac3b97bc3e03717e2906b3a6e349389e4ec2b3e6ebd83789964377ff8ffa0d9ae3ab7776671ea99797351e0eaca51d44ec8e32418b9f2141a2a386a6dce2f1e5aebc1446ed341c6568de48fc6c938bbe108285bb98d7bab131bad3dbb1c25a60ed959217e2502d82ae37b088dae0928742}
\pessHexLine{375b35e7c15aafbdcc30b782ed8d03b4b61905583633b6bd8198dfd33ca495783a9008272da08207a61d455c6e2538f20ec1b08b438204cfecc74042a3880b99721de48132758070d7ca36f5bc9f1a8e9433690c050cc818e00ccbb30c829ee08f96eb8d755f71b285afee6765c112f07dc8268d6e194d5ea8e14b9841d54dc34ef778da490110ab9bdad3f1f73b76f4eba4e5f70454bc9f57140948a7047894}
\pessHexLine{2096d0ce777c1e2da3348db26cd182a8e794f984f2c7b41d0e9f088ea9bf1a31560b5e380cbd11a955da102a6233485526d857a583fb3f3ea1f7ef1d293c59ae21fbe0f53d80715943e0955c9722830e8dc6c2a0bfd6bc88cf51ca9e956d3f59f272fb485a9ef413b0e86da30b15dc13a335efb52aa8ffc2061243d0e49e2a7ecc158731d0e9dece70b81107b8ffa527c8b5ae8af75ee0fc01bdfb8353b3c5b9}
\pessHexLine{ec816bb0da4fa83ea145671ef51e33c7a2684ca67ba5fb7a5caabd71f341c5d3adc8ea4af8ca9ef408f46de38db6ed1dd103233e9912f8c34d7949658b87c09c5b3c02e2e14ad62356d00dbb1325436c1b85a774e742a7ac1b08b13f028303cced0798d03b23baa34a3a9e79a959a45bdf43408d5be6c33e8d5b3348bfa0b6b27b0f1837a16f2c1d9afa7b72a387e5459dded32246aa8a25c059c66451f8ab41}
\pessHexLine{871d548fb00a8ad2a568173fea9318a836ea5db3ae140c593cddb0c1eb531cbdf1de0e121ca1ecc80086906985479b2efea0da1810028817042530b9b2eccb9dc0d3e2b3d1e8a1d2aaf1e4dd9d180e2640c85a3dfac88206faa47ba18dbe4951c5cc1e54d955d53393ad9e764ffab10953b09fcdf7616d72c7e239bc93631b8ae7a57b57b6cffcfa52e3b10839a47b9e3872e5a25f5eb591d16302a37b78b2f0}
\pessHexLine{d0e92ae50b1ca85e0c9ceedc05478ebf3219b161189c76b0cdc974c3fb0b850634d813e1fd730f206a44871f279df60e1f8202420c53ef8b1a855b6a9a003d8a769ce5f30908ec59f0f0c129c529bf736482f7f18953520ba269ce8d9129c71bc15db95279d6158f043c4f49ab848112e4fc44d6ee0243fe0f3ae13f7713f71e2f052c12e1880b3f7ed55dcd499674af23b1dd238fce59b6931a75e864ef0a13}
\pessHexLine{f3bb46abd9a994c258fa5834dc400e0edfbd713c8ebbac9d0634c653ec6577117c82f2fa59409e72a9408f3d87b882e4be22493690e0e9067e13bb570bff67b9c0af25852a557d5058cee6d3d0a914f63c1c743ce0cf1ae8c7d03d7bd23534b7b5f6593087ffa41829341a8932c3ff0fff81efbf504b030414000000080000002100685db3cfb0130000243e000024000000416e616c797369732f515241434d}
\pessHexLine{436f6e63726574654c697665436f756e742e6c65616eb53bdb8ee4c675effd159587a0c90597da693b8031525bd81ded428b6857e39db5056830a2abc9ea2167d8642f2f7d19c50f4904417ab31d24790a9c2002927c41f29cbce723e64b722e5564f1d233a3acbdb6d064b1eadcebdcaa2659adf3a2124f3399eecba4f47ff1e6e9c9ab933c0b0b55a9b77291aac9e483c77f264ef23aab449a6c9428549944}
\pessHexLine{b512328ae0b154a558ec4515aba410910af34845629d6cf24ac82c12615e142aac923cf3272732cbb32494690322950b9596625da88d02f0212249b24bb106d80046a68904f8be78fcc124932b55ae65a8c4e9f3b3b32e9d9f015944e06492af5526ca107e22f12cb9fc7cad0a59e545c91f4e91aea7610864034786b2c1c01b995d33c740ccf30c7842a23e49e8a32cf65fe44564200231a7459e2ffdf6b335}
\pessHexLine{f832abd4a52ac4a9044208fb67cc320d3c4b8a2a8ee45ebc6179bc90ab24dd8b311d94aa0af23522102bb9fb54c9a25a285995e2274fe85f6fc21b157ea2d6552c667f01df2620f7305fadeb0a818992b99c4cd645b2919542e5e5855aa15a40562a8892e552152a03617f5d8b63f1595256e2599ea7bf115f97e6fd2cb9cce07dd7f93e11f0cf89614cc312b528c55c94f94a899d0be316ec1d7c844fe2780e}
\pessHexLine{16042b932caa893218bf5419682e4d6e50f2254cdd26550c73fe4a64492ae63f2744215a077cd5df7a5f858825986b8c143ae717c70d95ee7cc7384599acd6529c6b5a2f445d22ba582f2feb05acd8e9b762996a1c619e95428a0a1011040b80ac0453497316c04812df4bed01203d549a0c86b2101f7df873fd2ce99960e419988f01e47d4ee6e0afe43a50ef02544100c2b7e00bd861697099cbb4d4ef422c}
\pessHexLine{93a2ac9a37a2a02a64c4c66d8de78b4a2699b8fdc3bf6fbd78eb81746efff01f28d6b899243463adca3d9046bcbd185a5e04ba91302100335d096727f6a0b457b2bc66934135c0d09c1ff762d7d84c9d2df3341add863e4e8629c0c165218e3a06b6eb1ad8be6f5e5ab47b122d6bbe51c6ae1c28753fa2d49ebd2cc4be6c014b4b7f8b567fe7bbbc40e702721a111269350ab630417c7dad8c88c4edb7bf17b7}
\pessHexLine{dffc809bb1d99df8010636f0ce9f6a3d5b6fd12578b7083746a1c0fb96e07d65055e94bc8d40d8bbd23ddf5c7c3ca79d5ba31aeadbefbe0304b7dffd1b4da8e79b919dbb2b07a234d63dc043964884b4e2dd75c55b6c47577a6755e4bf2d947a25d7fea5aa9ea76af5719064a52aaa0e5401f4052c66744ac4d87c431ffefb3fb57f50f06137afbb2e2136cea085641c42addfd44e86156e00bdca8b61077441}
\pessHexLine{87001a1daf0447e81072576cc4edf7ff2c7cf5ae83b0eb79dacd15d75eacf4ce02b138cd02deea71e8dd7efb77601575a85e56aa43b4dba7130dc35fa95580920ef26500cf221006c541832b931b4d7ed7e05cd8a81d83032b61ebbac3a87c8476fbfd0fbbd24f55760921ea3d8de8a0ed30df8e6d2a885b9b49002439d5f1fc0e5281e7e3b9d69ab3399eef5cd7075f981967e9bc96955fd66108b002fc05e4}
\pessHexLine{ee64b291454260bede96226f0474fbcddfff463827f07a2a0b48662a55009b3803a06f61f8c43f5315661ca5dbaa028825c7c87ef9b5fa521539ccd50fce2a8feab426385bff08feb791a98b123df1f5a7d70abf0ce1a9d5bada1f84777e3180a71710b4895c2c206713659a5794d594c24900cc0b30da139fb33a5c06825259bdc21c0ca44d59e133a0a0432e300f0f3391b8ae9e7222d730c398c7891fc17f}
\pessHexLine{5bb783f46516a9dd384eb423f806281c8bbc13b1050c1d1840c9180467d30c8572adb958c03b6bb3a51b09739c0d3e1fe36e78dc3042526b702deaf05a552ff2e221d89c1bb40448a235629d193e2318a5cfb08433184e20086efd190bb49510b3ed8379170924d260cc25bb05a74379988381327f37ee9f3b1a107d7331ff7f2cde829b04375625619dca4227f81489ba593eed44d07884ae4d0a809244900b}
\pessHexLine{ca8892f8b22a608bd7e00ddf1698ca0fb81f11d0553ba5c1427bb3197fab59920beda04e6552b8621b43d2015f98568a83f04634f334ca0d8a420b5c7f7b6102e321219e133c13197189c1d12c6d354e4bc1e5231ef7fc1aa56a56d2124dc22b70b6c7f4043136ca5792cccdde01b979d32bfe92bcb1a537e2e4f6fb7f11072d529c7ff9eaf34f78bb1d35732e34c0679af82bfcf2916336886680ddb69e6af8}
\pessHexLine{e46aef143c28c4b7480cd6302ce6d65119978608c03fe29f192a4e67ab915533908e7822af960b1ff3b7bcaec0ec9516953f9bc3f86c18b62ab4ad006a1e7259ef61646c56b6a10d8ccc31252ffa6f7e06ee37e0e80112b091644019b82227f1ae5cefda750d432656be6ec8e42d7142cb137125ae79968e8e9809190c014a9af21c8d1d1513cbec52197ff18b5a41028cfb4e9bc7c09c99b7f7f6236244ed1d}
\pessHexLine{21b21134304188e2ba75fb64878ff447c88de88b2e1741d21d0e75aa3fe4b033ab5ca749d51dcad40e46a255529609c6659d1fb44916d8951787320dbd981c96ceb774fd04be3fb20b281f329116b80d272bbd18ff2bee0740e87acb6fbc18fe0fb26d53be2aaf641a18bb1a094027be299d8c3a0e4724c441daf05a61f83393b452c6ca3ee64bb0e61b58c96ff3ad95aa3558308f5ccb0ab218d0b1efbbc894}
\pessHexLine{d3649855fe02d3ac8a46cd23ae28724cf2480237ae7f0419d55193e8c7baf6d50916115442a664891245e827d95533895372f3d2d6c075b696e17560bc4ecbc28de19171153d1d402e5c7bec8724627c8026fb20766000ba028fc1b2ee8760a19b586d0b74f0cecebb0137390738a35280f1beacd04bced14b69c781ffc6b60e593aba4d1403bd982ac7eca0ce28d4349c500f68e8cd1a360c50b7481b4b7cb7}
\pessHexLine{b7982c76547ca17f4782a9547f5a5c0aa8e5237f590ea6efc932d9f10f17941096cc822ecbc6c1a5797e5daf890e2ee3a2d666dac15602f5e4205730d8ea7c33f562a843c17f4c1f6031830a9221d4de0d02d090b42bb0b72af8050f4576fb0fff255a1b2bf680927731793a532d593eb0d7008cd49283e430364a787fca8d5d713208771c340e843cd90f6d2964aaebbce4f2c18a867eb95fad84a43976d083}
\pessHexLine{b9e8dbf4ef8c7e67c232e5fb01b2444f520922030feb87719e209bbd94e01e7c6d957d0e63a6a8d66c6346dccd34ca35669a7fe23c0333d8d10c811783538309b88f065edbd51f04e49642d35af99463610431c2a51db6a5368863779a782ae57cecac79624a139da6bc43e3eed575273e64662b752a023d0ade7f0da5f7def5518b4d7082ef8c8482c8b676211d6810990030d29bae7c933b9ac911d9860336}
\pessHexLine{5063d86ca712ff9a699415d7f1c005998e6b30763c55541ab010bf28ed9cff31e25ee5eb8c9fc3dfaca15dc771d3f0d4d422e573ad27a7db2645eccc8713f11ed0af4c2f5a06b74d58e91ed1be02932a4959810890fa0203a2b74d3d03fc627228a5aeb3e45d4d86be990e6c3d998e99fbd5f44e8bbf9ef68d5e2ea6438f73d0f8e1d3b4fb6d8a840056800ca0f47ad4e9af60de66be99bafcfa125e9379625e}
\pessHexLine{9f3ea35d32c7353cf205178aac867935650bd5aeed6a0e28a8133a4716f416e26464336d1e93f611001b4da3209ebf23d8f888b0b90e6d2276a19649a638a8a14bff3800467d5dfe6825c32a3340366c85c987ec1733777a68f2b43b1bb7c6edb7bf1546341ccca756a72db64d306eb8bd225649602d8372bd86880b8a47f65a6ab481a1a983ad2e5411147814f7de892f0bdade7acd468442dae28109f0351d}
\pessHexLine{1096791215c71e3f93273449b3a039536b52af41cbba362144cfb44010dbd724a28e291d1451aceef6d0337bea7438773a9c3cae5a356d2151af429b2c3da3cdeabeca1ca67634af1762b0e6d03de886b0202d4231d62dfc2a273ffa1a5ce57a2c7d5db4a0cc991c503eda218398ac428fc065082ec013e6a2a46eb1d51b3e5ce1f22aaa73fd659282bb178145f01112dcede754ad40f4e38be6e88017cd78d1}
\pessHexLine{f4c0aa9ee52c3cb61d4f0bdfb2a11ef4360dbdfeacf2ae7f25cd51dcd3a290fbf67ca49f861ef5574f71f9f4c1eb2d53bbc6bc91c4f151a347bbbddf39e5002aad95a87b96c943964ef55ade1d4ebc30e405508b505873e2e4787e2dc18bc757f0b07071b33776de61296074dee820ca91a57131b1527570671eecd7ce7909e6d3ede5861f9953e38100e4455c5b8f27d4146936739d44d00d02d12457fae10d}
\pessHexLine{3cd46b48af60a9b3acd3143b84ec383149ecd08ad738ce54c56496d84f6ec815fff38f36ad66178626a36e44a1931bf0941bb341006d2680c805b65880e6bf05cc9e2518dc62f419736efa9d756933d946d8ca12dbe1865c588fd21a077c83160480f9b753360c89b75333261e0dfac64a50675d89615130428a5122b9d9b04b8f8bc5475eaa217b7211dccde1dd9ca1fd3006b6994388c907b6d8f56904954d}
\pessHexLine{e518dad1a24a23ed4a235fe28d9b5118404fd524637750ee7484a0e93e1a507bc6ade1f1839ee1f98e6ff26f3eb478ca1796d824511ac9127c3bf857a58f3639b0793442e131cf4402d03e95ab155d3ce1c47982671c38c734a0930c4a695a41c71a3da2dfc0162ea8140169fcefbf8a3ef11e0ee279bce68e68f7801daecd6a93e3b8b8191dc245c7845d25148465d47e0c01089888c0584c31466b8ee4adc7}
\pessHexLine{a9729c8bb6b74cddfd51e58d698c3220475b9519f58f3c4e9e5044de587554dc55648273f5263ab96a6d0681760a6edbc4861498b4b0ff61d61fead825c9e32005334fac28d4a04a4ced442dd4d1f37356114626ac7b3658dabda833be0df7b21974b426cd2ed487e1559183916c282b33bd8f22bf62855b1a767bd6854643a7f4fa57fb272e846e40883758ec521bd8c147f3c2cfdc88774d66ba90a5eaf4d9}
\pessHexLine{88044d12cd50ef5edefecd5f63abd2926a4d1a98db431b1a328434f02866dc3c8405082940bd4b24b5c8bf40cc96550366aad7ecb10d8fbd2feed910bbae1a19f35c3f6cde1fd1ac8f088bd79a4d7dbed126df66c8cd598280a27e2efebf798231f4da75db4ebf18d9f8b5a91c185fa01335ccaf50261e1613c355a08619a6526dc2d9e6529435db3d0642a319dd8cec71b63031b4b0497fd3d7c34dbf190ed5}
\pessHexLine{ee70ceac3956e619cde3c6edd99ce89a1b294c6f0c3212b0d326f738ab17d57eada8ae779a0a1f5738c3f8ebb7bea39d6baf221c2047178b48d71d49a6d859822e3058d4d6b5ba26de50acf171c2bcd6a9b74e213a0d425d85f12add2c23d76edc3ae1c07b45543c61af8c7a4dfc16b475944b06424be9c6ef2956168c5767639e6ec333e538c75b2459bec2894cd9c5216f5b060b3e9e26104018099bb9ef78}
\pessHexLine{cddbef7f68f6e2a3c3f74e1e3523964c1ecdbeca07f797acd3278dc8b3d1076572b992dd21dca9dd9130571e8517669b4ee7cdee0e88e6dbef7e2782614a710707ce7d2cb89d6abb693c60a42eeb15df6e5ae9af1c98125d0d9bd2162b8763bc6bd526346c5140f161ca3a5e66c494528566a35b9ca6d30cc1334074beef7648c03cc6e967556ee3370f9f658a3f5e1b9b5035f5a6cd58bf395cb7504cf3b9e7}
\pessHexLine{c9d9b792b687b9e2838dd2fc1b28956fc59a4baab66eeb46b7cde19de5424e3c92747d61918966190c505afba18b178a6b3d405ac61272b809b27255a7b8dfe1e7c282ca4e146fdee177304dfc2992cbb8c2ab8c6018937e58e21eb85901a5601e5eb447384d8ce20d87566c67d3ec3990c19fcc9e3c79f208acf6abd9a3d37c5da7648a3a74760e5148fa1d86804c708bc978cae70cd2441cd60eb62f97e6f6}
\pessHexLine{362b346e2e24ea8648d70912076606f79e25b5d6501a51b209b40c4b952e85f333e40eacc83a391a751d6ed7d9b5c2f0d6f9369051d4f35a50a9fd54cbce7de4dc75c76fd4d9ba43c316055467964fb4e10fb9e8add7c674c0849cde78aa96388c9d9c81651115fa6f4e3e5160d1780de64cc9228c9fef545893812459636b6858e84ab576a0705f5353953a2ff39f3e7a96e6e1f519deb6dd96cd5d5af400a6}
\pessHexLine{a3e4f4e64039228b6b15f15fe7509a29318774f05e8c6e8c8211301e67eb416a225d3f29cff2957229046a613cc8b8ed3e0a962367dace47fb40370748ee3498cc559c43f452c28f17200ccdcda920423bfe530a470b662eced805b4decd32fd33cf42d1716a3a8f31db17958ec13ec0b70b2dbf25d772f74ac9b5fb895df999ba0e8f09425956cc8d69dd50add7c86c998cd79f4b8b378e00f8b716b1b2faac}
\pessHexLine{26e134171f866713c6311faa7906947339c7c7331a5773c5e4c70199690014a9407e945ddaba4856f2b2e780cf401a178dd784adce49466035d3743cd0beb8133f8d4fc7dfa656e72e534c3f9d2a072f7778123b0a316401d65fca584d4822919aeac3f53b2fde752f95b08d62aa12a81d641765ffb8b9ed69224aae645a8072e1c5115d727ac05d955d7bb7d04996fc177bcdae8112126a954ea779bec1843c}
\pessHexLine{137cf3aa191790a42a811730f40dc81d0632a4c1beb3a7dfe91acb658ddb4e3b088eab7aa70f2c7d23da5cee3d9ae49d0c06ad09140b132efa79f13d46bf3fb4a7c15af76cf0c41bd16e9d3d8ee9af407d591fd0cd8ac0630dc69beead9fee1da5fbc312b6487f9925cbbc58d15f5cd2e9528df71a2abcedad8ac77c5d88a3150823a70f995278fb67a564467fa68177d3e464092ce485c897e2d7b3afa25f53}
\pessHexLine{5fb413f768fec342dea7b28c5f81916460d9884113c93a75de1ecfc7c48b7701905c74982ea8680d5bddf400d98da0efff1121e1c60a07c7b7dffc5327603a3f838049a307a2e60736719d1b4c01febd4573eb779c1598cf9ee3091e28ebcabb99f3215e554ac09125557bf70b0dd6161c4b002d066517f0c66d45c4dc6383d1c4e01f132deb6eb464f17493f865925d34e1bacd79eaee5fba6895df9be7bc3f}
\pessHexLine{7596f2001b253c77e9cf7206b43d8315446f723cbd2cee048448789b147b4529762b6aa38a559ee5ad284c07456ecd772a8d28c10fa982ec15fe947562d29ee2458d0d375ab24c5deadc15f1e2cdb5d6368619ebba2e63e2e2439dbc2a2004febbf38faaff0f504b03041400000008000000210098a05848ad0400004f0d000023000000416e616c797369732f515241434d436f6e63726574654d61736b5061}
\pessHexLine{636b2e6c65616ea557cb6edb4614ddf32b6e77a43d662c27ddb05101c772d1a04eebc66eba301c62448ec5a9a9198233b2a824dd15f980164597d974d17e47ffc45fd23b0f4a9429d9462b181075799f67ce3da4f9b492b5864341cb85e22afefef5e1d1ab2329b29a69f686963ca79afd28eb3c089eec7d06c7229339035d30401b17b45e809c69c5d1981592674c011539d0aa62f8857e53d0d2fad74c6959}
\pessHexLine{b33ca8f88dd450d5ec8a37319c175c01feb9947c8239cb3d2e72d60033c5b898c04cb11cc60beba318adb3024a3a5731ec3d09049d3255d18cc1e9f1d9d97affafa8ba3ea5d97510486c07cee9b8b4b39cd67252d3299cf1896079dff20d5b748c41a0984e65a5b91430a5cdd7d8811e33aa150c3edf379f3b0eaf593662952ee0a9b9175435bf41102167575095d829c23a439cde0b48e0f697df7fb65f7fc2}
\pessHexLine{edc75fe1842b0de1575c80883a0673fb9f3fc0d903800f90928b4b187e091797f6e70da1494295b184781d2549b75278b073130155ab5e10493c8b69b79fb46462824dafda0a2bd7590461a3f0b2db5c04091606f4e9d4a9a05151ecf20c1be5af2019e2e1a1379eea2cb32061ba0913ac467ebd33075cc19cebc24e227869a6a8af4afb3393021965027861ec8a4f2bb8e81425bcb8dc3257aa6653783f874d}
\pessHexLine{03ddb88e1387a985fa05d76f5806f3fbc6c58cb62cf8f8fef843eb0750ed84a734cf593e6242b1d8ae4df883a8a9b836dc3a6e58363358c4638e44f2e9303eb1fdfd17c8fad0b4dd926d75c9dd162f3781ee2637d9a528175b4af0826098aef9d8a6df5ed2c01a4f69959a2a1b1b80d5a46c7952348a274c9fa8f108f601d1b17e1955786b0ccfbff0e39b8b1ae10902b36d5e998e0cf66b3c68a5aa77c81b05}
\pessHexLine{20b6096cbc39dd8d2ee3192ff3753a0c5a458c82a0e5a5ef0867af6b96e9c775752f59dd166a8a1cf0712fa42c31084ba1e521c6f99a4393a02579c9348c0c05bbf885f36488abe1fdaddfc89e58cc30559b6e14a3cccf4a3d74fdc5f2ea5baa11bafe2ef8829ee779875e9daa860df51c2eb6439edac264b9ef04a389142c9dce4ab2d2f7d83e4b1859b6f552e854507d4495beec1f8fd2ac528fa48c3b80ed}
\pessHexLine{50450e259b72f86cc75bbd36ee0e961098393b59c83d33db5ca4afdd9d494ccdd43f85c30616ebe4704df7f5a9d9dd5d44c39ebdd93d78dbf88e777a77179bd46a8b3adda337630cda283756308c8b9fa7a7194e525c7b4e55508c2a39473e649913949526fc24b9e80b827d2739f18f2b638bbc6df976e397ef911a6156c89c127ab7af16e65e28769f46ce03c05202c298d608d594699ee10fd33eb2ebeefa}
\pessHexLine{1cbced7418e1079e7fd89e04b9af7985d88557b88e05964d86d879789d0c0711ca6788ef5239cb702ca32e1285ab9d72f0506a84de4538740ea20d35d03858abd1c999e36e428ad7b79ffe423088a9415c86836ecceda7bf57643667b65932b79cd12314b3b71361d1a0c107dabc0f8b5813f96cc56215ebbb79387a11f51477c94eaf21edd6c1daa0ff5f7ddda6aff4b7b36e6d0ba465b6a940beabdcb7a1fc}
\pessHexLine{e19210ad4b7bd7adae90596a28d2a1c47e44369907dedca310faaf726d20f196b0031f8665d277ac9604e7474c5095d8c939b9fdf89bbb1ebdd48c140d2916a4a393a48b5a8a88ad1b70a9505f8d9edef38fc6bf504b030414000000080000002100d04a6146460700002216000029000000416e616c797369732f515241434d436f6e63726574654f726465726564436170747572652e6c65616ed558cb8edc}
\pessHexLine{4414ddfb2b2e2bec991e132602a446260a432210448424c062d46a55dbe5ee9af62b55e57e8090582014760809b16483047c077f325fc2bd5565b73dede94ec28a6822d9aebaaf53e73eaa455e9552c3fd82655b2554f8c593fb178f2eca22965cf30b56e95af2e4eb5226ca1387b63e16ab523f29d7caf3de3a7b033eac4596805e70a816b83966196465b9ac2b6052b2ad8244481eeb6c0ba92c73b3116d70}
\pessHexLine{b4057521ca02cad4ab482548d419c233d2c4e225ae4b9ee2be22e6a02547b10295a88ac722155c194dd65208676f7905cbb942410e8f1f3c7dda77f9736bd005e97965c50b3071dc8f63ae14ec074840c070dcf08ccd324e1b1ecb722e596ef51dc0d3535c4fcb4a53b839db7ccc99d433ceb482f377eed0bf1b1b9ef0f8235ee905dcc565cf2b50699957b526bba0104ddce77995142ba63901514a9e832812}
\pessHexLine{be9966bc98a3a48f68c2181e6c58ac3fa18500dff05bc80b2d11be50979f09a543bb3deaae2cf956b9ef308e60b6f500e41a2e9fea247c8607f188556e796a958c065648c964dfc7d8e2f229ae4e8dbf838ea24100dfaf24af98e4036e07d6c998290d7e2f6edc1b0411ad8251ecfc675585e4f90aa12b65c8371a3f09d458828085c0978c6bb842371e8ae2769448dbf5ef7f89d16c8b8030b8ec5a9e5cfffe}
\pessHexLine{b703ca999973fd20e3f994bc9ce052bc60c59cc3d1b02eaf2691df44105cfac6e442a0fef14df73a47154c9c75fc3645d3235aa307fabe602b0ef84c1198801adf7256818f344ec214a11cc3f50f7fc03fbfc123a69670fde32ff41e809f8da3016711f97124027b588b716450e9d304d54f51b1e3c9943fb7bc781f381d37424fd20acb0db3d9fd12c2a3ab09d44a14738a2754db3cbf95658fd9362b59f21f}
\pessHexLine{9956392db7b3cdedf85f12ae89ce90ae13c8abf3ce09f7285789788941fafb962fc5e4cdab50a8cf9047d72f5e0cf8b6cf553c59e299136b6c288ec517f7f6a883db1d6d449a4e9d867bc42155e63ccc2be35aab027b07b9f91a49171d8e2d7cbb658445e9fac79f078a20ea18a19936d45414a35b0e155ceeb8341f02eeca2595cb297730c70c94e9c3a2c31ad7837dc2ebc80186e701446dd3deedbc7c1d40}
\pessHexLine{27f7763ef4741dc179722f7a295781694319c75a3afa11bd0f342bd36f95411ebe5d430e4b284c8dfcf53bc4c572268f968123ced8a5bb29a2397e6dd2a9b3f02b2ed89aa3993405d95480a229457199f0873827991143c1daaab6a5872ceeb476bf595dd19eb071abf1a231e8e8a8ea19ca530ac834f3bc2666572b305328e45db8fbb5d3df50c886707ea76d042e3e87cffe69441b15bc7cf84ded4221c393}
\pessHexLine{fe97a67a35080ccf7121a935d5793d8cc246e1635da46596c00115deb114eeacdce83db4daa113926dc5a430f3dcb7ba05792d122afaf41618c89503489b66dc41dff3129ec213932563c0065e995ef1e27bec2f2bd88c9cb408dafc593509b231baee5cfff4c70a05fe84153e59cb63eaf634d59fc197caa4011e485d68cceab4c4fe831371c5705a5e0bf4b22871b1505ad6661cc5a11e9ed75c6e719e0756}
\pessHexLine{78d8ecb8cc792228a15c695038f7c60b33cc9b919d42684efc8175b34fba3e1e47f896e115c27ab023153c15f38227784c9d713dbc203a183b91ebc433562c09c01db7dc82f37c6ccb9b11f4d7e3681d80f56d67d5096029319af6984c262c83cd53cb5c9f147f5e6350c5382a4c34582a494d58d67a641d08719ce04562b41b2a8ecc93e4aace34cd012d967d005f1b949bc762a3f579ef952816742130d4a1}
\pessHexLine{0b5c4ab5a9bd0f56d604b0399ebca30f918b6ff0306992db5df44ac9e28c7b4c01834c2085503c151b9e9cd9cb8f5335c2612aceea848433b645a0907309f015458aa894b58c2dc7da911003da2f6a2e7f6c1e75831a46aead517d129854db09d0ac7c716c535b815e996566625974d84a61b9edfef08d35b445a817e0c051bac6e4e626336aa2ea8efb06af6088b27626c1823097f7e51cfcb42e5c2a1c649b}
\pessHexLine{5f9cbe8bb3c307d6f2abf3fe189983001696959fe4b9bb3f9b9f2550a3aeabd1ee37099649ce922ddebe91748265e21b3bcb40d3bc3ce2f50ccb61e2b8c7953bb733ccea7e2d242ece4a44cddac23524a6c215d5d63d631f5d5e5a32d271b69d6de86c82708d9b4fef9e0c2dbae1e9f4fc44ef3ab9b130b51e1f627a8e45f443a115752e576b5d455db08a64a8abf8a2e94434edd88b2295647c324578a0e12c}
\pessHexLine{fb0d67e39cc46ed358747648f0c2daa6feb5afaa3b20a238fad9e4e20ec55d48d4ceee9e34364edfbe139cf8fa8484089fd3f336f34c2271861dc95faefa775f8205211cc372859793a1aa474be1f97e4c9d71bf9c69868899c1773a62948986b2ee5a4377943463dadc572ac0d71b52f8b71c6d50c4cca7231cd36e8ae756d4a8ee5c0decc1091c57f1d2fb8ad72232d55eadcc5071fbef5a8692c34da18583}
\pessHexLine{f06dd4c534418ce10083114873540397a6636569d4bb1b77d08879962997071d21b2e298b71bfe5a3e510b64596cd44c01dd822ea7de0b0ea7e1f134b50102823e67ce48047bb43daca3a132486c831d4fa7eef3dc9463cfc3024aff8fff2efa2f504b0304140000000800000021009aea390f60050000fd10000020000000416e616c797369732f515241434d436f6e637265746550616972732e6c65616ecd}
\pessHexLine{575b8bdb46147ed7af387d9376b532ebc72d2e6cb3bbb4d0d0b40965212c66248dad7174dbd148b60981424348deda429f5368a0ed9fe98ff02fe99933badbbb34bdd080776d9d39976fcef9e6e88c48f24c2a78c854140bdfbb608a79572255db9c7b97b7a5a8f0c112f7287d2a965fe65c3295c962acf884054a04963539f9082e44b1cad0061662c34308b2381685c852c8999005f08d28148814d232f1b9}
\pessHexLine{04a620e60c45118b17a0226e15a5cce3b2705129e439c77fa98ab7902d80a55b50cc8fb90b210fb210cd3309054bf21823495e88b0e41e9c4cac9425bcc859c0e1d1e5e3c7de575f9f3f78f8204b03c9157fa471585686aea108f02b84c1deac1415b3242f2914141cf796a59655312948f2fc1acee009e6e4e8053cadd303d737603fe35b5cb986ddab1f61f7f29d6359b91415531c98ef4b5ec1372c2e399c}
\pessHexLine{cd00ad0aaebc3215952712b6e480b663ed2ba1136457e8d318a28ea3ad9f6f28cc64a225b099555ec5e2175db4902f30db52090ddc207af31dd87ffc02035fae09a07d540eac232eb905a0b2ab32858d8eb37bfb1b7e28865b234e783227c05e924bad3058d1fb81b92b17f1eeedeff87149a17d44ef22ad5af71b6faa81a334e60b35c725986b39eaa34c8a656484a4ec6f5186d28015bc40d15aa8a80658b9}
\pessHexLine{51d5068b366d2c802062a9c9adce92e65ab4a185a2f49172957189e1c6a9ff4c93f140e671af603727226032d44f5d12275367ec89d8a64df7b26f8290e1b0740bb45060e7a86dac4d74e822e5de29ba44f42d165e1fe13e1ed4721cafd826894ed4f42837f976fd2d1eb68a78a845a2f8427d0c59c2974ce76d0005c99fa5e17f87e5f8f4afa2c1ce90499e98e4202d56fa586a33403ed109f53e6f85f60239}
\pessHexLine{36c00cb34f504a8925388e8eeeb4c492085d664064121857ff5abb2bfd2bd2878210466bf458cdd63d3ab23cc7d6f4b8f4cdc6378aa4a44d3bc2ec2de5b95c5250f284b1d60c9ef6b0b4411d2f97d88ea4dabac36583a45bbed14cd6ce0c8dd72dc005023ce0783692d1be105d0f777f9b7ae9de62567529bdae0cd1a2314f07fb464b9d6988acf6344e8f8416cda6472b5ac2bda46deccb5bdc8298adeac346}
\pessHexLine{d06ca40811c269b7bcb246e7b6a18721ecdfe447cdf60f83203d300719325c7f2f8a1c723d1b0b3f08921c9f3634393efd77891236630af6b6db7177dbeb14bb373ff7137e4bc28e1ce6a594b72f2593d26ee5b65d3175a217a1e6d3ffd35cfe01750e75970f9239fbbc2166ec1321c84a64c119656ff066bf8613c2b93fa8394661f7e61d461b4e037d1ad58524d82a5386307df539ed0319d8ce6ada50d366}
\pessHexLine{dd0e9646b110cb845161c851e3d547ec61a109bb7bfdc378bcb87b4c713474da30c00143fbf4787a74ff94e3ecd1b44e545126f398cff18bd60ccb71aea327538126234c2eb96ac1cf8720ecd3b3ddcb9f1c67766f053a1005de481acfe6a2710677566606ef95aec9b43f801e2e4d0b02b214b3f154cf76ee406f21d29baeb44dae5818ceb11529297cb7ce88bb7bf57d335397b14ea596d0a6f40f220051c1}
\pessHexLine{54bf63f6e4e404cec7d729a8af5310b0147c9d9ce019de78105906cb38f3598c70db664851e806d51c0f9e66e532aacfc7ee355e232e306fba3660ebb1ddcce926db7041579f6bc7adc9353c4f27f7d51219393d42fbd7bf36b6fbaf6d8a871a87d60c8cce1c49f52d0858b9c64a6007372a2b875c9875974a6c36229c193d1835d1e378cc156e6d7478fb8caa75f81dadad53348dad56a7a8b6687247f17aad}
\pessHexLine{dbe61a447b436a323d36e875df8105dfe0a55c37e40b570772c9da35dd8e4ed8789236a5c08b2ff0aef39a4ada7b63d561653d5661cef530d552aa05a6ffaf6a6a18c5e14c5ea36f5e439e922c2d0eedafd5d0b9a44b024f43fd77e765ff4f504b030414000000080000002100fadf2555a90b0000292a000027000000416e616c797369732f515241434d436f6e6372657465506172746e657250686173652e}
\pessHexLine{6c65616eed5a5b6f2447157e9f5f51bc44ddebde5e7bbc20613248beec8a0827ebd80b2b619956b9bb66a6d73dddb3553d9eb113241ed02ae10981108f915024e017f00effc4bf8473a9eacb4c8feddd98101059459ea9aa73eadccf5755934ea6852ec56e2eb32b939af0d3e3ddfd8ff78b3cd6aa542763983b1a4ba37ae96deb8ea42e73a55f153ae9f59e3cfe9ef8584933d32a11539e1146491d8f45918b}
\pessHexLine{72ac8491132562392d698d01c6f8474ea69912491a9769914b7d158ac74f7a392c3553192b71f4ece4a4735b16b0574c552e5af32fe539305c22b9ca0a99b4078f954c587a71ac4c9accd4733949b3ab0e96b54578fc40cb392fa3cd90c7912e465a4eea814f67322f671371928e7295349630e10999e6d942c53354dc7e3f56699ea8853850b9517b69ce1f76b351a1d3723c39947361f9ee82d9d2611a4ba4}
\pessHexLine{eef58c2aa3624a9c2672f11360569e2b591ad1fffe26feb7b4e058c5076a5a8ec5364cf77a39e8594ca6b3924c6754cc4c2fa54e69e4b3b91185113be23035a5b8f9cd1f7f25bc7df80aae0047954a1b412b7ce15dc3f07e78a2ca32cd47c6af7978d6d33be2790a3a95c2fb28871d2da1dfeb4d757a294b85a152683511f33429c7d17931cb13205a1779212d632e375f7e3d17fb02441888f3ab9e106379a9}
\pessHexLine{44a6f25139deb37ce626e4818da2fad46f138a593e2cb244ccc51c367885fc7f248a891a49c7f2526633e5387ac0d2cc26c80ffef8a149afd5324b20b4a4b92c1ba2d474b81e76db9b2523b00d12869aa37249a86a512d93658d1b5bde03f1892c4992285311fead36a6f5ab1ad2b063a816322e314e80ba65bf5af1da5f891a8a619a4114409c881c14e300c9d2495af237888b61264742cbfc425ca82b0e02}
\pessHexLine{91fb1843367190d4cb379ec2d80044084da9a6c20b2505be2ad318bec4450ef1e7eda5e5cf551c16435012e86823dff7c5879faf23342a83a0161e2a4d926cf9fc8524c22f43b0f61804d8198054dec5ce0006378507864f549c26cabf7d03966cf3dd84d8b642a045b6bb6480c17eb70c49912b11b59d80babc808cfaacf2019bd9595530ffad26c7160390e31ef4db2dfa95b4e55088e2426bd4f6dd43c2a3}
\pessHexLine{20336e40dcbcfdbd608f8b398841819a418e6814c9b391c79c5b1cfd5001270e594354da9968e0a5c36a1f24f24348a843737e003e0745724bc5bc540675bf33e6c4cd177f21cec89bad776fd6a83371def4ab1a61a0df42b7ccaec429eb15588103661ed86421cd821753fe8b6570b70a34b7c4cd927c262fe20843ad115c9b7ed035bcd53ddcf71b9c5602d5f1eac8a23513b7f3dbf603d83fba56ba08b092}
\pessHexLine{016098c5eaf06570f3f60ffcf9e0a35205324f22c8aae1593b114a9966fb45a21a91ecc924d1626d11e226fd5375d5e8d321b1f0a88afb18c4589630f026940b1c77de7c6760577847c57496513f76ddb0b59fa5364a5d2083b50d2d866d776d5f74f0c873b9ddc848df469ce53b952965c42494530018096d44ccec8278ac62da7984766a08be1fa271943127d8273cd8208ca5290f9f114f689202e77d6608}
\pessHexLine{eb6619ee79f3d55f69a098951b4f035a6937a68d820c583c07fd6fbefa5baf875e4151ee65ea7e6dea83154bd5a88d746b77ca526a48b663352289e1af658301819caac0402a67da86be07c4d3690cf43e0c91130f4272e341c88e04e591172a1f5822ab3c0de340409fd85c950db805a8c4f9316e0be32343f1cf3ff1a4350719c35b5dcaac03106533984f2156601236f279a729a1558f2de24a2e58bf24e7}
\pessHexLine{33dadc9380e985b7cbde17fb1052586cef5a4302d5c017370ab3620458347b294723c5431dcad18057d9a03105a3c54cc7bc9c65ee682d68d1bab1dc2fb7b11477f6126b5e9faa9097565d698c1f8908d90e5a75dfb924c5ee459d2cfdb0ff4b1e643e0b187bc1307b09dfd234c08484a8da398762b1a04b1d63b008537302b0acd1696ebef8b59081580c0c8e4b22265a54be5b5e1962270416bc100cd4bdce}
\pessHexLine{8319ea6f547ba4df6cb76fd625d0aaf559d7379c17ae091bf1c6866c533f8f710438a06d125f7cf081d5d75b5b29210e8a4b28c2ad52b9f0adc9eab6faed15ed06e707addf15be27cc83a03de2734fabfc015ec566895d13817be4fb611ffe6d3906585c6cfd8fe03346a7e72ac7fbb601f00f4d576e86ec806a558d4553ad86e9a2ce283f2cc118468c2189308750ab36f47141d6423b115be54c4078a21e37}
\pessHexLine{bffd3350c563998f40588f7ada7b686041a25719db7e9f3414e2dc75fdac19bdd17f5e84db120884ba95695b8a8aa76f6d0c7beab938854f67f0f1fc2a024d00b8026dda51c460c93ffece7136ac73ad2ad777251a89549f65474541c7582a98b4633d47007a0b2468285321fbeebab6366fe9baa551a8a17c344eec6c8061b815a03ce1d6991d6543209a5988796a0fcf427c2e723c960d7e2cf430abc66c99}
\pessHexLine{86518c71294e55700f71cec4cca4f94878b4731f184003dd5a32427fc908f608525f39852a8f9bd06abd2180f44e33f41fc40c7644dcc31c4ea86045a360f5ca0f57775aaddf732adc51be5d516c97eee63d1419d1d5727b5c6ee59458b8f064079d715a50753ba53886b38ac33384d1ea0c89e5f4d91bba3e834f83a78ff6b222bea03a32c79bb50aca5107599ab6f8e2f26e88e77a3a03c4461f67fe84142e}
\pessHexLine{0734fb3c4ba7ae094fa4be78053ee656068c0001cd728e6bcfdef71edb7e8c30a2ba10d400d8edfd2aecc63a7ad78105797e8522aab6ed8bcb2af6ec3d154963cbd19dc0b3326844ff2cb28cd2fc35691b59c9231ba03eba08cacc480b4c2f98528b522c6c5766f438e8c0a764a805e7e4031e5508031c2c4127d7c0c7b2894d81a8bbdc2dc22d920e38710632f1a523aef6ee266fe8d7e6e0ee62eb05375f7e}
\pessHexLine{3d910b8ed8e58bd0460141bf91e7b972f0f5a2e5929ac312faa245055ea622be771c96220c7db735a31de088ba1109ad479803d197242a89d02411200ae3e0f84ac7b276e9ea5b04f2b202d3abca15dc0e4e57962a202e7892738878e8ee5a6f0f71e25b17ee4496e8454fdba365b39913c755c45f617e9a6fe27e6d0fa677c17ecd27d7fba1fe56e5b71938acae8ed99b376f7f276c284766aa62d712d8b5b7}
\pessHexLine{a541959eb7a7037ba3118ae7ee02da601a8c2f6b8b6a65dcd9a4c5fcbd0ff8602eeb7457fdbc4646ae205a64e3402d588f439583a3ae34e8762ed20da4bb54cbb0c62a1d507f73a7e44e104c7c2ae0e93dccb586df283ada29fe50ac574026c253075d17617fb0e9fb04a739bc60f9596dac53d77ce83a3418a6f93ed66bcec8a0dd7c82bb4e8b017926c0f03a6b60d6ef6410118ea2181a630c3d87c5409ea5}
\pessHexLine{13ba2d809a36f6ff1f53df34a69651193f5a1fca79a4de3c0828c3de686f974e3f51bf80d339f688b3c6dd0a1f98fe2d708af638877305be1d33fc875a9f5eaa63b0a409331805261613bdc6edab0062041956f670febb0539fa353c1cda855dd9c462bbfef89a290796ffca93772d01302563dafe945461df6be0fba67ab33c1d167a7256bd69ae552e8222a025c47e18d6a1002143b0cf347c75ce70d0a26b}
\pessHexLine{d4b5d1c7e02c9f973a550623d4bd2fbbabbf8edb507a27c477eba74f1fd52fd3fdfea3fa71fa87db1bd630fd1f3cf2ce11f0f637b6fc0dfcc6ac2032a1bcd9f10a36acd9d0fdfe02834b27c6197d1f22e15c6566c3db7ee4f51f75bc92c38e3e4eedb33be11cbf1b83654c3829925936a35f005c43c1a392870256e0e5bc12bbef6f6c6d34a5ee5001d7f8ed17fc713a1adf86aec98877c36b7aa3d5b3b82c74}
\pessHexLine{e354c655b3bab16f5d3c11635b2003fb2287d73ced05c15dc74a5a75d67a61bfcfee4baeba4d8ea5a5f834b83c64dd7197acda2e5f676b375f5d34827de90bfca5f7ba8eb7b823ada0a4a9a479673f75637060a55f021dd4bf00aad6775da1ffb73de455ca30bcaef4fe5f79d2ab9df51e2efd0ebc0756922165ed9d6feb55d0b59aa6291178ecb48d8bc2adbfbce3df6d35afadfcc152f97747f9de93c78fc5}
\pessHexLine{cf0c3daa0999219cb81213081f9d020eba86ad62c0c78d5fe6e9622e52fe015f5c8c958606c7f731f443bdeaa9f19b85c1f23b25a5fa83bd55522ef16df292499dacf77ad09cda07cce9daa7d7ee67ccd6755fd3c79d5ab7adf9ce7eb7db0ed680b42a0c202af1ffbb7e5ff92f504b030414000000080000002100a95d23b83d0a0000821e000026000000416e616c797369732f515241434d436f6e63726574}
\pessHexLine{65506172746e6572507265702e6c65616eb5594b8f1bc711becfafa8dc86de116d327002d0a2858d56010c38b6e26560010b62d09c69ee4c342f4dcfec726819c82110945b900772f42540925fa0bbf24ff697a4aaba7b1e24974b39b0212f39ddd5f5eaaaafaa86715ae46505e799481a15abf16fbf397ffa9ba7791694b292cf455965b2fc362f4327d684cf9f5d5e8e2f64a6e479729d977115a5177150c5}
\pessHexLine{7926cae669ae2ac7f9f8d1cfe06922948a03914051ca42948228205f43154988d3b4aec42a91a022e4f94889b4c087b0e5338645241d45f2441682087f2f02995510d645824c2b3c18880c52f15232c3be8c24cea460bde200e2cca1fd540a559732844a141212995d5711dc463243d6612995825006791867d72cefa56c20c8d302956496a2944e1089f21a39282d4926a8e4a38f9d4ca45215a89d76cc21ef}
\pessHexLine{3d47e51c272f50da607bc11e18ba7241fa5da2dd32ecbcca0bec5a66323cf1ab787765781d5ae645296e1d2743c9da2cf6bd643ac7b94177f1ca77e730834553c8efe1ea42067148abcf5ec1f912dc5b05b9c2ed2f63e479f7c7bf8fba636e2945885be770f7e62ff075c13e73bfc85010f0b1d1c87142b986bcae708db87cb7c03fc8e57b3ec256bbe6e0f90816bcca92066c1c80d7f089073ecc3f87ab253f}
\pessHexLine{fa67130f5ce18150235cc635c0b8a88208c47815e365b272b7e818de7a0de80449e7ad3242990d95a71236b4b581d9acbfefe4695cedb944c7565ecad4d2fa26b23aebdc8a3cba6bde08175dcb5f3b96b5ac4663cde1ee4fff4416735835a81b1a51f34da15f8c1daf612bcb9c542dd7093fab3a08703f8eac0ff255253034ee7ef8b7f084bafbe13fc4afe2ad48dc4888e819c98df90ad31bf22c69e0ca28b6}
\pessHexLine{d4eb9870fad4fb77800eba16f6a177826eca68ee0779a6969f19d23d07994c3fc1412ce61e2755f9af638cf80ae6a0197290987d375f2959de50b28f4ef3215b62cdf6fa1c3dcb6bf9c14ede77e861ce9e360563f57719eae7d353592defbda83a5be74938b45b54a0a33b104aaa41e03ffeecf3bd9bb2eee3bbf222ab814c8baaf16bd2c2636e006647213026b242ed7877d9ddab56c30f44199e16f5c7ef6b}
\pessHexLine{34264e83e82f6fe1eaeecd9f7723a81f10e42cb91101a2c58e7dc8cc27804a66f3839184a1548a4cb57166137840e4384519df50d1210c430fbcaa31825f1c86ca174b8b912f3a107b01fffd07798683e86a4931e75e2dbd4f34a05d6dccca66e94df4d266366b66b38db27186cec7d21527e415a380cb04239d26f11a36f3864a61c674e309c84449e2a31f3dfe989e4d7ad6d83bd40c7d55c86060d6975c48}
\pessHexLine{bf2e43599259eea685ff176d7e1a655091f174be510604e0eeedbf067b930ed7064426ccdcbbb77f808d079bbbb76f07c7d0857fe3557cead32393e7222e6f63b4d17dff0ed9be7f37627f0fa5f6891e23c9214040b35a44c8d0c52d20684e3af32953b02c206d97fc3ad9bae34718b42c1a68da4bedc3478095da43bf78a94cbd9c5c6ec0248e0ced31b82500200ed4d918f255e36bfd103e2836cc32e176bd}
\pessHexLine{42ca8d591830d60a7bbbfcbdbb377fc5e6a90ee417953187fe2be51a2384b45f351aefbdf6cb131fbc759d41a4b8d4720ce9e42ccc9530e7318a8e2876d0da966f9c5588cbdb4e0e2200ba6539d0b867cf9efed140e13d734eb7e089dfd70b65edaa66bc3754afa58b548fb0bbeb086185f3d15cf17d6ee91d164581f61d242c7b649d3d4f7c1d4560e4f4888c0d10f5cde04ab36928561e37a45452f9f91ae1}
\pessHexLine{90fe224b9794c6e875d13f64326652d417ac638d15445fb446b82e3ec176c4066d479c29d4b2bc8ed2de69749886ef4d737855a33423f93d414466125ea059a96936f54c7052af01cf356d386c370d6aa33b1c0dc13c242015fae7503931548adb7722a26fdfa2c9dc87bb940f1bf4212644481503d5d8207235e84bc3d88a4113e30c2defd05ef31c4f1c5b0ba8efc66d636427844617a3bd65c3a75c3e8285}
\pessHexLine{607166784dcf5a82e999deb59f9371282a81657f2b4734ce3da2710c6f4306355996500d28e242d2a8655550fab612ae42d417489df63c7421538706ab755c2a82aa0459f060a534b5ac1ead308242024954a9e6b18be72b5ba48c145fbe3abd79b411306c1e27d0baed52f7127da73dd4a0b40584ae812ae2d1506898c03d390eb86a39b6f12bd0ba062b9d2c53236aa51384101127e75bdca5a29b4a9c4c69}
\pessHexLine{463cca7b5de629c791af1586f1586396ce3293bb86935f90501ffc56196594d92fbb3f955e8433c220bb3e84b7ef57654d9f4ba8a92bddc1c456a26d147496907497c4cf6090dffbdad8737442c00a02102b58054469904f18c1088db6775cfb43f5f0cce8d0f22ad8177098715e8984b62922ec0d6092983bb0fd2df9b81d85ba5b901b5bdefb1e6cb1d99eb01e74a382d7e3f51ae7e8d97cc34ab2c840e0b0}
\pessHexLine{cc2f71666d63d55088ce1fece3f9ddcda118e9eaa0eff97bed4ebf176d5437047598aacb5ad4db8bb25df5c65fe5615d580446aca322cd2ea7e60d32ae6a090e4da31e17d698b275384368434adeb1e660f1cba8a6953ab5f704249d80be04b9a7677b93cdc19becdfe57e07d8bf4cafed40280723e951b478c766261e1a954d158d01fc3c564d4ad5398844762d5b143d586206d6505cf866626b23c7b3c06d}
\pessHexLine{2645add2f2fe572a5c6d08d231bb6e64a990c5a1f77f5813f21bdac31c7cd9beb423fd31a63d28925a39f4a22745e2321649bcd5aff210d7f02c85a0a40939c0701ac33341af8bcc9b40f60f3194b48a5c1d7a6726ca58e1f118a7eb0cbd456aa0fea908b097ca91e9fd15eb362f5ffaabbccec2ffb7724d01c30f269f7ee42ec6497e4dd3dc478b1f53903ea01e99735bd56b463058bb22c553613bd4d9d1fd}
\pessHexLine{c83cdd9e6c0c9cd9e1b0373f1a1dedf17e1d224d509dfe48c912dd217450384e29c33446479460b6898cf4dcdc024b2bae7755eee935a387d1dd1bec5e73c66c0769b3ed39d0143d4486a399b6658bf05fdb99cd7b4ed8a9c156b0e6dda5209e5a5ab91840581e753c622247f4352167523f9c707cd1137fe9b1ef9794af44c5db54e0f0d3af6ef3b6a8983d3fcdb3dc2fe3eb08cd59cde65384cea4757eba21}
\pessHexLine{ce449ad6090d1bf8a18f76cff8b1aee053bd8c394acbf4617892193edf284c0897bbbb48b7a732ffe503ccb796f9b6654ed082098c1edac94576121baf05601d2872a5e5f85a0ebd45a445f0471dcc2ece3042a7675bfa7342204ccf6c237142d07431c300e2775249262ef9540c4c2d60f32897749a4de7cd30cc0ee419c57286b300ffea626283b8795d3a9852e4d1610f93d1c38bf2d09f5ebaf1d2ad87ee}
\pessHexLine{c492d04e1ac39f6b4289109e2260eb6101eb5d25b240da1f930251544c8c9e08b9388c9d2f10fd923c7f894d40266f680cd6c5c4b020b6bb58ad8ffaab3abc46bc43a4ce1ec26a974b4f453f0b11051662c82c8213665e32ae1ced935ada0ba2bdefa7b7310d8706432fa127958f5ff0f65855b2507897d35ff4cac3d9e4e7fc2eced058577dc3758fa8172df1148907b5e434f535885268cde072f0f6b6ff6a}
\pessHexLine{f810fe27d7ed919f106df40cdb75331fece3d1c3eed535fbc7727ee8529c41e777548acf5a7ac76974d3a3ba97e6fdd75f701808775094effb3066e2ad4e112a27f4cec9915948ff3ff0d3e8ff00504b030414000000080000002100f18f77212a0f00009436000026000000416e616c797369732f515241434d436f6e6372657465506172746e6572576f72642e6c65616ecd5b4f8fdbc615bff3534c2f01b9}
\pessHexLine{2b33bb9ba207c76ab0f6ae6127aee3d8410bd45088113592e8a5487a484adab8017a2882e456b4087a4c0f069a7e82dcd36fb29fa4efcd9b2167286aa55dd74013245acdcebc79ef37efffcc268b2297153bcd787a592665f8c5f3d307bf3b937cf58ccb2a13d24bfa263cc8b3588a4a7cc9c7a930539e9dbf7811de4fb23fe472f24c8a4912f34a3c17655ecb5894ce2cb50ee77d51f3acaa173b663d9bf352}
\pessHexLine{78de87777ec5be9c0b16f3a2aa610356108f0cb6aa923ce3f29255fc42948cb38988f3094cc965324b8077966413b1663c9bb0a42a3db1e671c52ec465c81e57258be722be80d9699e5fd405136b11d715d0c997409db369b2865f96c0187cac8021d806580bd99d0fbd8c2f4459f05810cf0e3c1a4314c1f3f242646c133df642913d6b45381359294ed319b05ecd1700286b0e8588b4b8c87c26f98275e164}
\pessHexLine{faf37451a4c914cf01489bc107a9e0d98344c6755269a6f4ec6ca6a85c9038f6a899ee95a28af242915bf0f52301028e0507048f8fd43f9d09cf457c268a6ace3ec2df7919089e2f8a5aa1c74aa144f6bc2597891af1570079c9eeb2274959b1abbffc10781e1f8fa558b22259e6d57d383a7677c85665988a6c56cd0f73f39399b7e4692dcc3ca01796f50267c1471096c9d7a046133165ab64025cddc53d70}
\pessHexLine{22b0cafc760bc5c6e149c0fc969c19f3bc42264bd06c56cd452ec582684529973301148fef116d2dca908d2f3dc6e67c29d838af41fdeeb28d8daebe7fdb59948a08788a5231ad581802817c2166dc86aae470b8b8e1c304d4a562fee30c80250a418b1b410d140b29c05cc40b5ae683eaebb98c28112e308cf8ff1e8e269780ce5be61305e28ca606e184575ca1099481399a1ee6d387999eff1990b7f7e8a3}
\pessHexLine{12d09660980958bebdeb0f37de755a672c61c3df6e5ff8321985709a9bc7870423f11af6bf7ed3218d843107fb37e75a82bf622fd5ba8183b0f916e1d2d1e6ae455ed4a9b2cb689a54b0f9b366406bc531bbc74ebedaae4cf8f529afc2225f819e44f801be6e0e9a30be44f7974c503b8eee81ca32f8c7b7556a4f5d0fcc6685a2d4659118627536cdd38925c0c7205d9954c932a990dd78ce33300dffe42e5a}
\pessHexLine{f4573d7b83febb92f28a8d61a55cb19728179f4c46664c53ebf272f06b20129949da5abaa083422ab4fd35c863db0b7c7d91cc323141271a3e44de7c8b9fc0d265b60e360e8275a073edf9ce71b3402f99f7acb9c60bd0b12a376044d3842e800e70066a6098534ae33bbb07642ea0022845445ec8c81256926765940228a84c69a514362a453a6551d0fc5a28028c26edd6383646d589f3acac648d560adf7e}
\pessHexLine{f9590b9fa1a91d8132bcc583b78075f5097ed15124835ee110507af536e8111a89750818f48019a3962e7e8ad6bd2d341509953a448b7c12c51ca2d4c5a69a65f562ab9aadd109f55836905e8749f9a422c49bd3c8a75159c7b13aa08ecf685c7d777fe58eb45bb9dea71d1edfeb77316879da318e8cb2cdf1b7146d9413441da8b364690288f68679965eb29730afba2cc85b022b99b2dfb9a7e123f1c0ac91}
\pessHexLine{067e901ecdd9b1ad90bdf252d0c0e4eeb4626f562ca328fe0df361dd05c80e61b8a2b0c8b2d6b02120591953f800d633b518914f614529c4050908b9de139507e28273950a020b21e5867aa1af02a583aade5a930391935221f61cd8823c08534987051481f926fab9a4fcae7bd33e1c840a51eb9e9c2b7e150d4880188a1ed09014659d2217573ffea406f2ba3a3c3e1ab4f3790149df447338d8c61ed1b9fa}
\pessHexLine{f1df2de0eccd3b80edfa530dbc3e465b786651c694ff0e7b92f309ea36e3a9147c7269529949bb027e2b610acf98148dd749b219e4fa905fe0620f8661a4569886ec735452a459ad729d232d553a01b1470ac8072b0189560a163061409b52fd56f19e190e1c056cf882686e7e74d3b26db8a9d37d1f8a4a6ab33b3f33ac071d356e92b3a19be461bef54a0b60d65af9192462cee8cb572af90a6e661c66f3ff}
\pessHexLine{2f6b305ed6d504cc20f7f0468af18e0ef9abbbc355a08da0cf5fdb2631d426e32cdab41cc4564e5332201444573c4a32ac8f4b81e6204c5d3ccd559dcb931418a2da3954b5f634e56045254a2d05cc8253c1a2326e0c8b080c5465dda10006bbe2e02663a83861539cbce0f2a2b125b592ec4385cacfa96eec984c53a4f9eb70c10b8452e95208629ef5e9862964f6a2fcd6a26c1984a67e44c42469c4f5b47a}
\pessHexLine{c6d97ffed189ff14e7c720396808516df5c0b2471d665578dd523b75a3be423342807770aa7410cdf0a992fdda04a1999ba8b996cfd16ec675054f5509b6191bc1fe2987b6c15903ca8a69b2669d40fa9656e8791b8547c03ef8c024a4091d1d7101bb6f2773f5fd3ffbc32d72674e7ccad3122c4e27cce6e01d3383a439295f4026e9d601734cc67d2a44098d1d45ec16a89291d99eb1bd6b69abc2000ec4ba}
\pessHexLine{62afd417aa4f71174ce3264d82a653bcf9050e830f15987eaf920a33b43fb12ccf147bb4ba4572a0f118a9592542b08679ed4e94fb590b4805f188229c6ebe23d4344049ef804e2d82b82d06f7f33c0df1a7087cca4023a1773604d0828840c78a06da721662a192d3c1d5b77f87e13a168f2b31301a3820e51d29e2339109a9627dbf82efdfd070cb44addd6c08de154a2e72fd0aea29956004b70d38ba6c1a}
\pessHexLine{51e0be32e076e1451d464911c8f35460b9910d7480364318a877e3dfc573a4f71b5f46c42b76c9d6c3ed6d9557e88ccd2a28ab4867e6d60859c7d2143f68863ba8a91a09341a8d69ae809953b447c59e8b40d336ea3d1fcc97230a75e718b8a1c628000b70a914b6199f4981460f80ab284435889d110ec07dc6693dc19c91675e920107c9040695ffc0f889f10dd74af1ba4ec0df42fcc48cb3528325002f26}
\pessHexLine{3a964e92e9544815e5dc5c2182e403e93979c28aaa662b3bc63ec0964c91bc92ea1c9466905d7dfb37763fa9e0f819aedbeaf969f15c9ade43a91286212d85bc4e55c17d8eb3597ad12ed5d988d5351159dcd6469df53ae8f8fe8e843fa09c4ce0f9d346c6cdef5c4847adbcf893720ca1bb71a2fb7af1fd432269b4e9211fdf5b51b3d9ea0313e44df7048fb75908dab97fefce590905716fa7108b78c5426f}
\pessHexLine{c5dc72013b1b52d9becd811690966433b743f93dd4d1ef39ef5058285b4707bfd905ecd3662bd67622a7e5cab5eee926d326d92333c1e991698f49fe2913b308a81579192e0aa954a3ed6605edec4e8bcb0acc9a50f74e2e84832ca3459ee54abb9488d6e1ae0307182c8900999eb44c6bc74e2c341b9b1d2d50d72d2cfba687d6ed533a4a6c2e023fc383f71b6508b61ee4a67a58026030e13ac6e2dcbd02ac}
\pessHexLine{490e46ac2e2178e853b921e2bbe2617320e8f1ba926ecd693be7638b778314c215ac732e3b19ef3d366dc1fb398928ce2538f08afabfe473c179f5390e471d74e4b4a2488f2537963fbf687c2c04122197aa8bd37609ac88b4a3ef306c5460675855aecddd2382eda7c9da0ed01a43369786c5fdda270638eab57e2d641e91f581e1118e3aacf7b7200163ad6d5bba2f7d02f9bd361e588e24b961eba60b9046}
\pessHexLine{26b0ce897445573457dffed5ad84dda03ff25c43a0b46260705347401d21d522d2caaf11777b3f4d36b7a3e7734dbae6f44435acef94be752eadde3195dbbc02bb2eadbb4152c7762d78a764ce4db69d7990c44089e534ca34476bb02ff402dd94bdac4451eeddd9f3f7ebce694414ede1c96f0e7ceb6a195cdfece4f038383cfec8bd65ee555845c268ec3ede542d18e8ab1d2aaeaf7322ee46a30d78f034e4}
\pessHexLine{e47d01641cfa73dac5be81efc1ec0430db03b20e5103ded6874b1a3d23ea0d30ebec04b5f6c6d0b5c41010f5b467605dc5490cc6ae23d23abaff01fc0f14b3b9bcd1bb6fbfc271586df4e57fc7ecad94a465df70b45d005e553219d795602fd33cc6a7645275941238999122e3790964f13c8b05d5f14fc51f21dc8234fa07d791828a5efdf813a6f32a9ae37ba66ee5f8315d5407cdf51b0633f0f47be2865f}
\pessHexLine{8e55a0516dc81d2882a3c446b59ada61d453ed4416a9f26a3fa73d00d98e067b0807b205d4b471def4e9e430a16b830c6c9871394e20079297acc4be0e8714f58ec800ef592a748fa674da2dfafdde4eb4de7c0a3f7f795988836f9a1b6bf6e988bd3cc3121c2deffc357cd75d17ac2a2aecb8fb0fc13a376f348fd9a7417bc583cfdcc45e1acc7c73ba5be799e027166331d14ca89ff7da00f22fd352be2501}
\pessHexLine{b37f21e4a2ae542ea889d0a19fbfaef1a2620f524deb6eb7d08a6da583cd7bcc08ffd59d3e1ee375165e4b656e2f8fe12d71098a34e3ea0525b8f314e2c08267974c5b7b0827994b3e131e14e8b059c9c452e0c24270ea1b4e912e66c5554eb75c8b857eb6d83efd34ea2675a8a0a735fb3a37ec6e9c997c65bbfb31531fe1d4ed2eb999b76a6c8e6836bf1827153d75bc1e76afb97778ae603c231dc5d557df}
\pessHexLine{bf6527078fd8d577fff2a8275ff1246b3caf3d15587538dde2898386560647b714e7700ad5e69e474747077e76f808161cf82bf8ff57401dbf1d9e3404788c04d47baacde55b57dbbdbfbd0ee3664852a31073ffb3fd533e2ba6ef242d1569f0e0c3ecd0df4eb67902a6d9906296c00eb284a4c23c3802139ac95339831afff0979f0360bb693bcce35682db865be62600d74886157026548c6cf5503f5b6b8f}
\pessHexLine{36b01f4a2dea14fba8f431add809700fe5643030d7788ea2e25d7d0fa11680930305401c0cd827d1e09308c330bd19e369ac3d5864a9e6193d2b40f56a0d4f2b9a7df04ae70e1a40ba7a1f15797a99e58b04728c96bf66bf21fc478fdad4d55d3998ab8bb82d6cbd1357ad31dd862772d0a7f4b0c2759e3aba83536d5410b897f212ab6c9c6adeed37cff53d283b07ac242f4c2941817f0e609e32e0f06a9ea7}
\pessHexLine{66a964d33c4df315d000aeb001497b36af0ef4830f70d28bc64d9ba5f870879ed47783fba2f74666b1fbed4eefbb27bb51becbe3582f57064646f36aa5e98d0cec9e89f34c85664684d99b539df07cd39ffb9c8e9c3cc8c2a8b9a3bf254eb49ee2240c9e5276ba358fc2de85ea72d699fa2381f071f64a28a564444313fc9af2ecabeffeccf8a0a1cf83f0243c1e1e212fe03c9afd76f555341903b2ea585834}
\pessHexLine{8f6fd171210678e0345e76ee73cb964c77b336653dddc83ab406398a678eb72fff28454a77aa74a267d7950d0cfccb6daa01b3979ae9fef54fa8e1d13e88bea9059d79a4e8669a61dace9c459b0e3b0931a0ab163f4c137dbdc455dda3ffcae8b9790464bd0250786bf0b8e941e9bc95128b8d27177dec466e82cb50f751b347f4887a26d989d73cece09d16668720b53d07baabd1d7d8344f295cb9ec3ebfdd}
\pessHexLine{dedcfac2ccdfaabe41a388caaed4c7057c781e6c8fffedf853a9ff02504b0304140000000800000021003994274e781400009150000022000000416e616c797369732f515241434d436f6e63726574655061796c6f61642e6c65616ed53cdb6edc4876effd1595a790ea16c7adc964361a2b034bb691c17a6614cbd97d3014826c568b3562936d5ed46aef060890c5c2c9531020795d2058200990f7e4793f45}
\pessHexLine{5f9273a9228b6cb22fb6063bb1c7a36eb2ead4a973bf54492d96595e8a676990ac0b55787ffdfad9c5b717593acb65299f45512e8be2e7723d52dbc65dc959964641bebe9265b5dc3ef6c57d302b79dce8b3e33f1117198c2e54a9b254ccf36c21ca588ab9ba97917857c97c2d0246429419bd2a64226725bc9dc1447c21a3d152dd65a55806eb240b224f9c67652c24ae737c2b01401ac12cc4f07899ab8514}
\pessHexLine{b90c229917a22a24830c167204b060551a8c60657ec72f67599ec38288de2cced44c16629ee5621114b70008a016655ed17b4f1c7f364a0156b10c66525cbeb8ba6a6ffd92111c8db2a54c45ebd59b204c64fbd1256eea97591ef53c7e9dad8a1e28351ff0bd186225cdbba8b7f56c3643f2360f5e07e92d7cadd252a5372fd25916c1cffac17375a3ca42bc96858a2af93258a844837cae683a2c8f58174480}
\pessHexLine{cb3ccbe65ef3c67af84d5aca1b990bda3ace80c73779b0188d0a59fad99248be08eeff4a067919ca00163df9e209fee90c782d67cfe51258fe39bc1e8d52d83188465512490bded3687417e48a9efc0a489315e254bc5245291e7ef3af7f279c0bf87a19c0e24029100c1ae18e46919c8b1c49e9bc8701171e882d92a070e1db4b0544f492209449211e7efb2f8218c3c4f448c8bf4923792f4ecf464224b2fc}
\pessHexLine{063ec104b95896ebefa478ef4de1f9d23013978447f0f72e48605804ff56f4e484d140792bbe4961ec26328eeae0e39addd9387d8b12bb151b7bb44cab85cc83520ac77e4c089fabb483b043980ae5ba3dc32f82258cf61299de0093f4de80ba2a8d507140cfbecd222956b1cc2560f16b565dfa94b394310908d8b3b267ffb7000a9e21985e6a38b7f5a337f0ed0ebe3dfce6f74025584488ef599206698522}
\pessHexLine{80e42249b810ef8582e78ba09cc582165ea932266c3d425c9cfd250e050a96b992c5dbbbebaff9adde0cbed7da735ecd6e6509a4c9b2db6a49eb389d5761a59208287d4274b6e07a60da404605fd31ef617fe2963edd31cd0a509e597c8e1add23c344f761d9ed6caadf0c798ac41c3e14d542388648eec69eb74e77f40e8e6007c753b32d675ea542e1e4c258b6660590367bdf205060aeb35c2e4408dbf567}
\pessHexLine{32498a5db2c202e0585442c038c46dd1590befc33ffede08d5d17e628e7213aeb51cf97d4a370b0a70296d41aa49ce1f08bcded0163b61290ccca59d05cb65b206c708b21431003f043b1ed14b051bcc4898855ec8e19580c27ea1de4b5ccc77bd320f40df9d3eeb007ae3cf60df9ea7ad2510eb955aa872abb481cded88164bcf78ba213496588cc045ab3bb4486496e51ccc453a93af48772e10f6af562225}
\pessHexLine{d54693be95f19aed599583a33e1557fc01a6239e57ea269511784acb2979b4c04af0142fab4a360f3bcd00cfeb2a8781831a6f3ed2a68364830418ad10146bbaadefc3a0ccf75a79da244c7ec2941b08193d0846a4f1978ee5130f25ea96f0d54382bf8448f4128245245ad7163943c8698bd1831b7a466fda67ad3f8a7bc6d0351cf4e5bb039838c440c2cf120b630c352a677d4ad719f36906cfb245bb2400}
\pessHexLine{77dc2304865bda9205e98ddc623377ca4cc79ef6a0b65d78104bbfed15dbc2b44396fa7789e2d4234bce854709ce6b58129f2f7388cbf372ed7a90611d26699cd45439f0974c4f2d5a6e1da791266b5b8e4cc1109a551ea5095fd30b93557cff731d83e9173a97d281aaa3dfe0b6741e670d27d7323bcc50619887a9a30643f6499ba2b409ed1aa11dc896c024c9598561f0eaf46ce522f5bda960d006869418}
\pessHexLine{2c6e511c18f8f0bbffc47168ff269adcb8210f3cb4a4fc14dee1830920eb818a94af5e340f3d4c6478d23c096e26c47b038509e92dc00d3b0393dd097d832d5549f9f0bbffdab4240559ee5f044925394280fdda39129a0cf315adbc3116c70efbb6538ca7213ceacbf9503e2bd24248943efc8716dc1d2301960dba362b3a6980781d46ddc814a29044bdc704b568cc49aa120a1ad56229de0e2f744d833185}
\pessHexLine{17018253b1d173b65135c406a6463e0e206b8144339537016530a7c2796268e038c1e9e9aa703bc80b2e73dca9d2b814b626201900c6076830c05b2c731bf0c4fa8c8c635c08e55840465c6394856500620ec0926c25f349ac6e404f610a2eae70ac1ec85b8bc5d3af3481b21442c42d549a404abc9820e771433eae3df92e2849ce7c50836b02952d00cb21b97a090121686e19e437b2acd5b72350ceda7c3f}
\pessHexLine{cfb244071a7385e379e258478919fd787af2b7ce0a520523891c7b60e0e1bdc40205a4520ecf231e1ccf3280cca9bf534cd66e2352c44c5ec89e31b6e56fec64cd17b3b4e62bb1d15f641061034910d2a8c58f49acd9b0a96428e9068300d737d5ad2b081701d3b591295ebd7f416b8e0f8602a7199821c07c8222d90bb74f2eab749e41c2d9a526520fde46b5c4906dd7b5af2cdf2a02607a7c56ec4f8d5058}
\pessHexLine{260056a1adba1554626271aeca5fc89958ed53042875118061c6389e00376ef28cc179d91cc41dd657a80f3033beed8cadfd667706a5e26685b2bb82f6be6716ad653a631755ba46f637e5bad410578a9ceef429ee971cff3909d5a9090a404e577a2ce465e6659dc1d6b99af156202846a974980fac9511cbe57e19f2784a8b9a50725fef282c7725a97c41846a9c5697b20ee7b43ace7bd6ec01a2aa5ba090}
\pessHexLine{bb471c1a5370e80c23e67611da3a56232a7c809dafc4db7670de197ebd7f20ac93485f875207259384f6a121b11264c404ca9799bb69758c44c1f22c25a04271d9173493258a97c883ad116a33184b0a60b89e5ad93fce46afb3a8121fa35980074f5bb380ca20a9ed4ad229c62e6cc1a767ad77cd9b5a546a9a37bbc4258b2a443f070f20f34910399b3b3a3bafd9f308593a63421287bce082deada78a570d}
\pessHexLine{63900096ce238350e8e4bbebaf0639a501dbfc12f12db6618ec5b30410a9f23bf003104be5c1ca6e7caca89ecf3ea4ee9870594a04053e1965b9ba5129e0398b256966245179f209c9b60852c06a99a819a03f878d81c38540163c0910f007eee78060de16d443319e6366d3f51322ffda6d54d2388eb4eb2fd0fbeaa85f5cb82610d0398fb6e0015b708482f0bb362930fee1ae1977d71dc470fb2c78fc8c71}
\pessHexLine{bef074c7eb4abd976c4d9df88d4187e75b96bd28c1d9fe524540e453abb20fdcaf92aaa8ad1dfe395729fa91e7cc196f45939c50a53a2e6a5b044d82635ddb07d59d65301b985c82cd2fd68b85085c9ce1e214d2248c54564de456ec0cdd7eb26e6b908ae84ed0fed0eb4d82d46342b22a43a46d45a69ac018fd1b6aba359ce70867c639b84940d967d439a86e52e0c0e76d8f0512c895deb9083dace85201bb}
\pessHexLine{516ccac7f4c24c7a1e861a9d6aa179f8f00fa215a94fe8512b589fe8b1605b3441cf9a4a382eb1368fb3d6e3a25a52a7b83843aa34b9a1d0d6e33297cb005919da489e1510690a87632570a862edb6e63a39d1a1293cb81ed0fa55113e174fce206095edd1b04221cf515a9d887b9b1d968198fe4d8ad60995e7059503b0db1be2505a8a3370d7c51cbc862b3a1d534ea6ce2cac5b6820205df8d83fd6d12243}
\pessHexLine{3f4f76e53b5a3b241adfad2462fbdc133f75b5e1b10a281cd09f09bb2ed21661f2efd9924661c410a451d18254db65936482b1063b6cec26dbd6c6541a90a4c005ab58adcabee9ff47034b20ec678c7e931009e01562a8413efcd3bf8ff6b1168f632bc2b5cfd164c2c58883b41de6ffe17f981e38fd4fd1701e84cd0ed7008aa197d116a50fad41188ca9a5563f066e94a0c0de69198ca35489513ba4d3f392}
\pessHexLine{89726df8cb8cb5137cd0ae495c4c62f87f34216b124da84c172f279c04e8fc1fa6f30272ae523934f56b5fe87fa6e003dc41310b74a986ca84a6bb827ae27311b1fd8ccfb35c8baac0800ef139085663f1205c52452c2332781db0f1d206ba03e6b5a940fd388997dfaaaa5955876e878220faf4979515545c7f38d1696ae31d9a0296b32ac08061b099c1870c3ea00dc730c7e588dc8a65eab8854311d6304b}
\pessHexLine{ae205886d8db29624807fef0df3e1f7c42397337e4ec53398f42d7b4c6d957f9da077f52359d63ad2da1895bd7a6b5f33f39aaa3827113081847d39520aa38f2181f1ceb44fb11bfb585ebcd7a13c40c68bfd3928aa6fe422e42996f96b3ef8ba14332d60911dee33db636360761c0ed5c06e08ece555ec651b0f6da6bf3a1aecd0331e015050ad27de1e2e9108e67ee0d49ef1f3e7cb82f7a0adef78315ee5d}
\pessHexLine{389050c54db57b2dd676b51b0573278cc95519796f7229bf0d96182cbc48e4e26b5fa5e029cb1a3e701192bcb2f90a62cffac8876c3cdcaaa7d21f040480fff6bf447f0f384455651f12cc797b56fb7d36476e623f0d708fdd1ed6672b23dafb1c9272de998340fd2cd6691fb2d93a74521fec7967b34edc6f46be3b4b50f88259fd1847af18dd7d8f5fe90848f3193750cb5dbf06c1aaf0fa9db827d6ea0323}
\pessHexLine{bda742a4afe6f30e96baf07349851f7cda6e4e923986007a691072c1f14f1bbbc5b5ab41de7ee401b0edea4de5d7defae2dd7e7cdfe3688f25b1245d603a81beaab78e66c59a6f355a93de8364ac8e04c45648fd00940bb4a9cc83881b3de66113d0bc9bf875cf42eb2dc45c113a2edc3772173965008aa1bdb0ac50f3162b48e75584b1f8ae2359689fb941dbaa84883186d020cb637172e4b4ea092e3c33b5}
\pessHexLine{b671237447f5338235543e20c0871dea1a8b290115e2325b564960fa9159d114d3003235b8e9f4310511181580d94d2183e093cd58cbcb201044e278e24d2c0597645431e213ac30a73e120d14a662a184870b5906515006045ca5305244a05c6981e13495d00ccdb930b43fc91d8b514dc5a460faf7faefb17372a413c396cabb208c3727e32f1a1d46d0fe6a1f84faaa6fa1ae03f12bc82116c1bd96888e34}
\pessHexLine{d8dd073a80d710c26c89de4f9fae28f5a837a5bf6f14e0e8695378b3f276e7e1c3df8b1fd89a4c7654df0eadbffdc0d5346bb56db534c2d12aa059d3f6a99c710e7658b9cc6ee677d4a0a65a17d795c6b3a3a2f4c67697c37cab13e61e49354e2d4142716155f738d976be5d4d6a98d75fe986a5e91ea4597513dbb933d0a53b3b1c9e1f07c91c675bcd61165c6c2124251da8a4084784fa4825366be9ed920c}
\pessHexLine{a78f3f7462806bca1957879f3c3d713576b5d79e5760617831da212e6ece695a0d437cec270c8f90756b082c4be75da522856a4b98d51ec9d9a339802c689ff10321b781a8ce1fff3ab67ac1a60b8d0285509a73b916c79a6c98d836d9ca2dc88ab7fcc709731d3d02d521640464b39a0ababd1d5ad2a321bb44d44799ce076b7fa88d903f641434b83ebb30b2326548bc5fe9c867a042b9c3087f0e9cf5eb50}
\pessHexLine{dfd1372f5e5729840f9413171e01d6ee7b13be37bdb611aed9c29510cdeb8f251c4ae923b28db3eaad462f14db616a5522ad4ae44f41a4fe68d36bef5d947259fcf81503acfbd052c0a6e9f4c8e98d39dcf1177f36d6aee7e4cf8f9cbd1d17abc3b47d3ae0534bd8ec3e823cc19e885dc3de631f275f1a3f31b436d37dcbcabc774c527716d40c429f423a46b9f608fb1c74e8cb84360e3bb40a403d078d270d}
\pessHexLine{a213732482f663ca8ac60cf5644e07c1d60dfdbaa6468b98425befca4d2be17b6c51a088c3e70b4bcefb4e020cb5ff6d5e9d4dbf6c9d4e0082cf13fd19496f16edd260a81a6befe5ba3903b321b4e3fd6509fd8a3ef9d554e066d403f9746351077b7b8be9be3606c21c3cde1cbd665ccf3ab1f2d8f97c5867dda301778bea111e3921ebca893b9e3ebea13940dd07f6b8372d0fb60ead1d3f9271e89c8232b2}
\pessHexLine{75e0959a5ea3f0a3e86d97e84f0615f8136c526711639dcc5e261d6a4ddecb3ca3b3ba5b6cc300cc2151d5a02d2be28f0f174973588e377bddd8122ca3604544de432c2696f1ba5033207a90e7c11a74a0ac9613d8c48cef68737f2fd767d43e6b4e52917404b914c15da0122c63739d65a92f2a54287965ac0a0421f1a4814650440adb93c9baaea6e81710a8df1e504f39e096d3f78cc105afe3d11e69b503}
\pessHexLine{af560ec279d43b969a1cfe6a1f7a68356f0868c5e260681b2b3b7d02b6f5c06a1c18e4a3da6c9fec2ebad7270c7baf4df755fa3b5740f7bef939b28f5d7ed49dca8fbb2dd52701f581f34d593ae87068b3cf033a0d969cdd727d9beed16d148cf54b17aface8739603575af7ddef63c8fce01c4daea199db4fbb1ab81f49d0bacc50536de322c81ddefa49cddd03b2c2beb95b3588731b98cea87bbb1408dce5}
\pessHexLine{f4d846a73dd3ba733c4c61a30d28f5ca65dbffa26df7a3e6374890c5a9cbe2041aec36d1eb987e2b87a548de887d08e242552832f80138fd2ac5eafa926fe90954732aa65389bec8f292fd84913d9c3b0a9222133779562dd167e4542e6c40359244c04239073b49a0b00b8fc773717d805f7b14b3b92bcb42efeb5786ae0dea0d69bfb1794596b36667d32db51dd313f364cf2bb344154079f3daece35c9c6d}
\pessHexLine{898bde449f3f19b5080b305e06743dc5a2dccf2c7743013ed843aaf882f33972f6d5c13a1b2654d001013a0c06bfbc197ffe172cc77408d0346f96749e91ebe4d95c4820bdcce917d980b792422d16fab796a0bc79e2bb4c242a85c86854cc029a11e8d2767368da08283500050432108cc18808021aa1b389a875a8da10c76733b9bfffde1457cb8b6f92fce2231c79b761e134acb219f5a5bb8f9faf73c7fd}
\pessHexLine{56af8bd5ba2dd3d3441e6a1487ba7bbe21ba567b18fb0956839876da57874518761976ff167ad81c05401b1e36671c5102fb839d0d8c1b6c4383e5b618e5c0df0d53e35454e147875fe15e9115ef5a59e71cd8d27793ef4ddbc92ad1673c43231c04dc40362ad8853c6022b5c6f5df12097963dbef7157a1bd2949cdf1faf0bc75f0531b247373861a5089f4ebb3980eb7a6a48f776ab2395eabe1038ffe2e59}
\pessHexLine{aba97ce1559025e61ba3ba88d76c58a8284a248bdeff6317d4d4501b5be5f478819f8dbfa8cb4153d73d0aeddaf39e950f6412e5ef40377f6b29832f403dc25ecface3b60db83ed52c333a42075b827190ab1ffc9b0d7c1307b7ae969aea917c3779f8ed3fefc577f448a60cca39822612cbaa7e7303736ff251eb9ed9e18969b89973b6f261abbba91b2c9bce73c363d60e887bb2acb478ef0c34147e70abd8}
\pessHexLine{fa6e2c1aab94c99778eb04437799e53bab4473e66c8f7fc2a6ccdf17d3748830dad75b63950778341a49200afebe83e15f8ef77f504b0304140000000800000021001d7f378a17060000fa15000024000000416e616c797369732f515241434d436f6e63726574655068617365576f726b2e6c65616ed558cd6edb4610bef329a6a79092cc44b4d2a0298cc27193b64093265680000d5261458e28c214c9ec2e}
\pessHexLine{2ddb416f3db40f50f4984b81b64f907bfa267e92ceeef2571265096d53d43f12b9bb333bf3edcc3743468b2ce5128e13165f8a48b8cf4e8f4f1e9fa489cf51e2e711475f3e9d338156b46de153c66582bcb5f2e9c3f1d87dcea631be4879a0a74e51a439f75158d6ed838fe00993d139829fe689442e60967260746b74c22cbac0e0402a0df0054fcf9143c631887c26d185e773b4d29ce420a20fd29426c092}
\pessHexLine{00f4fa03522224cf7d3d5c6dc03842940498217d24d28583db56c2162832e6a331b8ed96329aac3fb3ac9464a035a95d8315182ee39405edc1f19cd0d09a80fc8f821c1fb145145f1a9535403c0d395b40276202e524cdb4430b76f12512e4536452c0f0ee1df5635909ed982eb2dc4026507b6f596c3ae5780e784e2e3f202802b0135882909809b80fd73ffcecc0fd2318918e9e9df4f5787fe8f4ec257d7e}
\pessHexLine{e7f5ec72a47ff8c961a96d1a6dd3e5dda8eaeec8b2e41c538e0b3ab230c460b224a0e1cd12c83fa3ea7b78f904bf459ec2f215d8190d9620e9458e05f4635310d0cca34889fdf98bbe583a60b74cb26791543799ab87af7ffa557f93ad5a4707e6ae31cc84e943059f800c683f926fa0590370fde36f5adf4d1a8f7da5f141d4d057e1b99f361a3f4516d47a46bd4ee167394b64be702928599460708a3e8d2a}
\pessHexLine{51bbbd814baa288a8452e91c79bdccf55926735e8bd0114f2f49ff9c51fe720c23a1f3eb3e2cfa4332a23a79b310f8125e666eb56e82af5f7d0ae90243463a38cec81ab87efbfb679301fdd9b55793a98644fbe6b892b344804dc7e12ef27812e3c47ccd244c401db033b0767198b607d7bd7efb07ad7eff0e5896c59760af9ff586ddb57e23a0cc6041a0cc505f3c0ae7524fe305f325b4ad5cb35a2f27b33b}
\pessHexLine{bca9a0721cb3647527ed2f0c9d0d2ed4c1f5bf70c03a673cd284f5664911a782e86b1235f96f9fa8a46794f2a8034caf208d57347ce28e51ca2809855371dc942567609f11c7d382c769809a8d6c4164e9cf1fa8c913b80235efb874c43ca2243ac34be1c69884725eaae14598af693a716336c558f4edc39eedf596a5603f2daf9cbee7f408469a3d4939371c7cec53b60a779106799c6b2faedc21fd9eb358}
\pessHexLine{71e1b46958cfb6a76d43e334f4486b7f589bc702e4639de76b268e460db33caf5759d6bf475a3eee50af0e22c0190855ac8c66d2d5dc48095026e902d61fa9027ea06a3050ace42c860cf9415d88ab3a4dd3bafa9ae29e98821fd284182849bab35ee7c47d745b724c89fe4097f319519da9e9da1aa13602aa140150f92ccbbe84452a4c392f6b8a76c49414c3f1314aca04150d1dd5d9f50942e5a6a3af2a21}
\pessHexLine{5d5f8eba6aba2b30a64326b349b29279a12496ada1b11a6ac05bceed56633c52396e90facd75a492808d5562fc8f568832619a41b25224c41a88a73aba944e5395dbd292f110e52986409cc1e9bbd434a768dff10ceb6adfc2bdb20cc09fb3244498d09a2dc1ae560a6a6b214d88385f6edb7c50b42866eb09512df59a832e0995096d89572b14bcc69b04e4a8aebc228f7574365ba849373ccd60553d520b16}
\pessHexLine{07e615c6b7f60079a53938da1a0cfb03b9a27e27488bc0ee5031f866ada31994585f51bb39e80ad3c2337546e684a8693167e00e07c585d7bc5cb9f1ca1e861e4f427ecc435526debf23e06f39aa1fd1141ce887ae6e0ed63bf7ef514fbda9fa0cef182d9979222b8a44b337ef8c73551c44590efadeb06ed08d493bb069e381711f3a6d8a75f3e92611d53c5eb81b98b689e27e543bdc9b6a87ff19d59a286c}
\pessHexLine{11ad39a42d00f3f2f1a1c0454be94e51ac257df77956d4ba02f4666edda329313e556dc9b6405f6113a5c2d06759278e341aee500f96cf1b7ab27a2570037776452691e78ae34e8161931bca5d8805aa4baf7db376dbc911da15cff044999845961bdb6dc11619f549fa61585022d85f25143945d3ec6ccfdce61b9ceaa8c168dc21835be24da00a15ede46c9153bd884899077b3545f6d240bf6f6bd492fbf7}
\pessHexLine{b3b65003e0f5ec4dd5b16f3700e8356feae6df7176c8f3d631b412bd3e876df97e73145479bfed0cff3e0914c0d434a08bd32a2ea64c7d001ab829bc8b5751db30f9a0fc400d92fadffa4af32f504b03041400000008000000210047db7c05c30900001927000027000000416e616c797369732f515241434d436f6e6372657465506879736963616c447261772e6c65616edd5a4b8f1bc711becfafa89c3c23}
\pessHexLine{7047b66207f03a0cc2dd9560035a8b5e323010614d34679ae458f372770f77b9b2801c8220b9060a72f42587e417e49edcf523f697a4aabbe7c9d752d2c64e04084b0ebbabebf1d5b3274af24c2818a42c5ec948fa5f5d0c4ecf4fb334105cf1b348f0400d174c7227dab570c8844ab93860a5e0f9ee85a342e47121cf04bb729c87473f8373ce64217808b3288d1487107f81ab482d402d3804761b488e4b72}
\pessHexLine{91cd054b7ac0af59a0e02a13f88c98933d87a5a1dd51a40ad7063193320a588cbb78ce045351964236d38be48238942cc963eec3d14327650997390b380c1f8f461dd9162b4dc8f09ce53c85d6ef63368d395c701985057fc292285e99057a835e7fc653c94f22fb6110cf338112264f51d4f69331cb398c3813c1e2a408e75cc10839e5e1591410ff4cac6028b2299b4671245514200f4a64317c55b05415c9}
\pessHexLine{6fd26896896494c54b2e1c477235c9722d78c2ae3f47b26aca9992f0e8930fe95f67c1050fce788e9aff39feec3829ca972579a1b47c926b0e1c67c944a49fbcbc9290493886a7c80adcfefe2fafc03dc5af8805d4a6e242825ee1394e2ea225432b46a9542c452d1fc397fcb75c64e09ec459f06214dd705cecc1711f6e7ff8fb7405453acbe210aa5f3f833c93918a96915addfef00fc761d3a9e04b527b11}
\pessHexLine{2bdaf7ccc8e17e9122cbe664f8f75fa1f1151909f90c420d7f706f908b537fc4958ad2399eed062cc747288807cf2d7bf8e892244443b9f628f74a1ef7895737c30f4895b87600623456c8832ce4c48d3904359aa125c07dc1579607700567e1630de053b8f1ecce848917f5be73fab67f534e3ba6511a6afe34e6be449c2ff9054b5f483fc6a72800ee9e15297c0bfd5f81c6ead7e8370663bed47f703b5204}
\pessHexLine{4b624398f0b597e9a3372f127c165dfb028f85534f0ba309ee25390932a1ada1497feb2f594cc2252c27917220c633623cf3494eab60c74127ce044facba26fcbb43cca959b328c073e969df7c7d961a67dea17ad06451ed2b242331d64196a2c33f37047a2d3a97b8445cc1f3ad3aa8d48f125c1a749ad044cc3ffe4e4b44dc7dfca0ed26ebc22a26285a1cc3138c326e67bd67acbb07dfa5030dc2507029d1}
\pessHexLine{9016d9f786b011c9da011818493412b62fb7483334e96c46676b53d9408cb48c0edd9b9e21e901f3fc488eb2847b7760a6094d4baaa46371aaed959bcc773f163319caacc158dd0a6ede7b8e585690ad216bbb5e3d9b49ff2b51a9599334506335f52ee0b1aaa841b2f7e416442c071b9172878856a6c832b25973e8d0f6938296de5ea2be0443e9b60d2d40dfa6002bba5b59b5a9f4eda8b3bbe1aee86b1a8e}
\pessHexLine{f055efefaadc7d77a86b175acb0196eec6b0df42cf86b86ff78eb1b88aefc7e2635d5b9fa265ce61086f5e77cd6b7f3d247a90b24811bb95d64c210a0b5c83069de7d6f06399f060ec6957516837c7a048058b2d1e8905be6faa7c6e0b3fcd98f2fc8ffc208bb154a6c4464d8526f53d4844095c132472ec3d0c3ffa91671760edcbcb938da881965377112c2625baa86ab5ca395a08db9056d674c70fdebcc6}
\pessHexLine{3f1f7ff8e92f1e0cbf79f4e0dcab297d5117bf81ad77dd06dd09d6b9e0fb9e9ff20fa8d035fbb6fa9bf563edbc566c379b4a2e969c1480ae50174b4d88bd455c3128da8db44350d60c2406f66bd27589f5dbea1828c5935c1de6c0eb0c6e7564cd55af7d584f03b7b72db7b43d1b80e53912c436762e06620e6ee908135227029c5f2b50bbe24503db96a46d8d4ab666d86951a729f1a7807a6170db3d25f69d}
\pessHexLine{2585918994eb51b60da3bd3a6c41cc5bf731eb6113f230318b9dae4bbd2f873273805f3772a571ff3d6e72987ce84246497b3cd579787404639a2e040cd35b358f5870c1534518403f2acc1c42f042f2d6bcc25a2874ca6c26045bf99a1e36574402dbe699c9d51aa4591014d862a31712192ed0f47a4292cdf444a391538696f48f53489482e18aee2cc3af396b6daa0813d9727f7f937b50d1e89b0185b1bc}
\pessHexLine{4dcffbea97c3cbe3439a0c727223c3ba270a5374d492376297d1a05fa4d1b212bbeaf575a98b8ceca9492bc2549356baafeb6224b7604b6e070e70fbc7dfc1b267a92ffb768e34402546b328d06035749fc4515e060b53a65f7014935ffb44e96b1ad8ed2bb87716db1e2cab488cb1b8984a55fb44edebef5891df538b62d4f74ef21b831c3e01e9f8f88fd62ffc24ddbc1b00b7b52b15f39a1952da5d1a9caa}
\pessHexLine{70e8829552de5a517fbf51f87fbbb8d73e5901a87f7899df68114a3aff5f95ff7608efed005a5174fb40a55d68b615bcad8bb8f7a8f30eddc4768dad7515873521fb1a86f2e0dea62ea2a1b1cbba624cca4b307dcd45a563525f8b5df3f0c8c43e73d7454689494dd30c613dc5e4122cf0a9bdda9a317124f83c424c4f23a116215b69feaba250a0e3edb3d5d8087a51aafbee418304906b65ca089ffa74f069}
\pessHexLine{b5ccc08056da5467760e4516fa335926ea735ad076b7d6858eadd2cc650b56d2e66cf3dd586c97b3b6a57ef3dae9ba6997f05e8fd5b251f0abf7e8af671641176b477456b76ebf9abf35c97c0618b2e6cc1c89464fb5752a3d5ad5ba58a2203649d25f7eafdda35a5a46ec6a2d45e31b8a8a8d6b91a6f015893ada1b7bd1c6a50ea7bb5c6fe97fa40d8146c04c593e7b44cd785346e35febb3d0c25c6b4e68f7}
\pessHexLine{4457412f0770823a1ca3615fc1736b62185cd69f4f2e35bf2f13480d8a5f55a546d24feb08925c561fd34b2c632cd60754ade1e701dd2152804ae1f60f7fd63f9d7836da5479ef732617e7689254499f728dbd867dcaa63c46673aee13810423b12d01b5c266e0a25a7a95563473a414af9a9c1e7640aa0f9875ca92b4ac47ba4a25fb1965ee8e06764cde8adea552ba51bbd2d1f650b1a6bc2d816297aa6a00}
\pessHexLine{bdadae360cae74883581a1d6e1da58a664d0ce624c53b28e4f5b25553461562750b3fbf018ac05d5bab1e4ab15fdb520d038b90e03ad2bd9210b432cd22933e88cd0d8b0679ad6be12f52a36368ec491766fc379bd75a596b10875d3abae757b5baa8d5e679659dba21eb5953a99509bb0f169ed02555d5b0642e76dc68c37a40cb71df0bd6e066af74da43a748a0da5807e1186299dd43311cd23cc3928230f}
\pessHexLine{ca1732e89823c5d11f10eb62057986e754695ed62fda9017b6dfd440a6c21257ee823e86b77ffadb1576be3c9dab85465f5d6c1d3632d11c2112e8459aa11e47353ac1298be9fd8f704c8b902b2a4aa3192cf028dad7d7d53799a8027be70502c24ff55290112b04940079c62807e38daf1d0cb37895664964dee1f169feb2a0c2d6da1225751f7da3272d3cc63ebeea0c88257b65b4ed25265f9be159a19a7d}
\pessHexLine{6de5ea0d2368977f1f76681ab6a1005ad8dfca65b86175e5ae65b5d120bc9310b57cab8999351b6bdfd1d8dabcb8fb5fff6c860822811eaff84489825f36863d3652fafe8e3d338626c3529aa721fddff7fed67f00504b030414000000080000002100d6bc08ce34140000b648000024000000416e616c797369732f515241434d436f6e63726574655069766f74526f77732e6c65616ecd5c5f8fe3c6917fd7}
\pessHexLine{a7e87b5ad2cb6176e4380fcae88cf5da061667c77bbbc605c8624250524bec114572f84fa3ec060882c0d87b3b2497e4312f017207f8fdeed9f74de6935cfde9269b14a5d16c3c810ddb92c86675755575d5afaa8ba336599a97e26912c6bb4215febfbe7cfaeccb676932cf65295fa83a2d7f9ee68bd1e84767ff243e8fc3b29489282329e44d382f4586034419ce6259089594a94813298a2ccc0b29e66156}
\pessHexLine{56b95cc08d85bcf1c5d3d175152665b51179ba15858ce5bc4c73219352e605119da924cc7767850cf37924d672e7892215a1b8ae64be1355019300fd110f137a98ac81a56da4f962b23029cea19029515499ccb3b450a54a135f9cfd6894841b094ccea578f1d9ab57036b7e996e8bd128cd8028fd7e3a9fcba210c3c2115fe3faf1db8b3c5de5e166344a604cbac92a920cf034c7a947a3855c0a98762d17ff}
\pessHexLine{2277c2d9aa45198989b8fddd1f5df1a6e46fbf168e826f9f03e3a52b9c9aaefed5e50f31998e040cf0eb309ee0e50f1ca6423f1e9fbb8febd128cb551d9612c591e672a3670ce252bce1199b99de846266e6825fb5a8789a5fc324300dac48a2fe2622bc98012f113256dffefb5fad39e1729cc2e52770b9022ee9c9768d3c61286a71b1777586d34dc56c07cf44610d722a6506a49cb059dee3739c6dd6fc6e}
\pessHexLine{c60b36c060932e82795894c2292250383d490fd1336299a71ba197e19a6980c6a68a835806f8912e03d056225741ae5651c94c3035e7094dda5df0e373e040b039d5aadc21d92a59a6f1a25d205c4a623452554607f551250aecfabe3a89ea504bbb16b7effe36a08ea89a197dd088aa3742d38131036a9a0e28096d2f9cce78ba694f6752df6c1593833e60a3c66550e66a1ea565bad9095cd416a40197dfca}
\pessHexLine{ebb7ab92867ef73fda8f3889444580893aadb5c2bfb05a7f2c6045feb92b22d797b1da749f94d727505a9544634cf490925fec369b865c51cdc08266236d54e2f62fff952f632f5cc0c3725982812573198be8f62fff3d1ad5a055dad5d686ed6c64073c4f6134286ebff9bdf80ca93e4727e8b20f0097972b8983be5068bbb8b3ffefcfe2cbb058bb7a8be30d7fa9929761b202d371fd2538df2fc34c2cab44}
\pessHexLine{2831fd675623cda560254cd12f537a7003031d1c7903238d245aa52a71e39f7b37fed8d50c918706765a4e51a1208757e5c2ff3a971266f6d325736bb8675ac881ebc11692249ebeb1c3125429832c54f9564150704a23a7c9c0225f34c340a117a0d576c7e75bf19ac61b52815a2e83952c3f8be5e612b5a836d9fefc3992468bd05c6bb1d184c0c8bbdf80306a71e3ed89f2757df9f1b448371264884a3cbc}
\pessHexLine{e598a4edb4d7da6bb74a7536c0cb44acebdb77ef0e28cd384f9c685dfbe734177ee94ec7f6c10b50741fff37168ead2a982d60aab6943e0ee475804bf237998021eebeb8b4af7c0029e9d50d598fa576b459f41560b5b0532f68dfdb16a09ff6ba96a0f7065ac13c4d8a32af10598cc82d002ac953603f60e7b467451b7e4ebbb30867eb183d0b240030526891820d4fa67d41b015845916efc0bda029e26f9e}
\pessHexLine{1c17148533ba32102accd4316e0dbd6a64e37952fa8822c25ca2e2e212d566e82cd0dc010dc54c0134b00a79c1cc83d3df78b0bbba5c297125d4153017117f4c369d95211831ecfcca8b2a0fdc20ec6a6486dd0a98d506cd0bf9e88dafbda83e367ed6466d0b9100034e7f8b5aa6d1d879050edcf5c744439cf2c815d86b54bbfe3942d733f18a60218030912e61c9080ec364811053842b5075c19cc53b8e52}
\pessHexLine{aa2c0008a4087ed095e22c3b428e669fc469baaeb240479f87f6270d0884f07f3cfaeb4dc6fedcde62868bfd50807c0d31dbec3b8ee718df0687a1c060d45b8131c0042636427b23353e88c3082a0ff62a5a4f81d6bd0ce342365bf4f69bff109fa469ec2769897761474b8f6daa79081ddb865dbf3169f8d9b34af877eddd804d7ad1c68bd6078c73ffb92b2ff0a2abfe70ed67c89e0766aabc1dcd5479f2fa}
\pessHexLine{d036b86a377c0159c8000abb12d574404becf749bb208255fe345f09c83716feb24014e4fa251821a8696d79949b466757adce2a6387bb96e43d634754f5161f49d8fd8ff49abbf8d631fbb18209a31b005f35ad9c2830f2bab2be578d0d44972204dc76431750eb79b8509c48a1b5e9ad741f7bc318ecac2743d285ad05a81e7daa6bf0a4f6a32609ea7b98d69dda6e3e2ef5252415927f16af7b8e5c5e5f42}
\pessHexLine{2eab929568b06a5c76671db0b85c13ce2578768942579e66d9eb59592e3e0e108cf1030da6756aefc6f5eea7ea5c44daa9b31ffd1a536c768c251001e2900959de1353f030ce65b800d6d21c137196b6c1bcfe084984791eeec4ac523108171c0ce5eeb032204c11bcda102401c1420e2d620cba0b954b9ca2e3860df3e8ee1ec619dfe951357a9b0e4422e34063598a97f8cba09b0e38b4b08e1e3b21437e9a}
\pessHexLine{940ad3147e14f4679e0e67621612ae871c2ba4217489f319567c4be6790e728d7b44e0617856f12d989c1f22a781e9a573e7722dccf6d2cafd6cab7fe9ed01186df7c68f9d84b30e72e236093d0af438ae241e0fed6443463bacc93d30ea77dfeaf5a110056870ea832b367e75862e82c747381abfc86bd25cb3f323f03c7bfe017d2cd0c1055afee085cc37401e1f34a8ee1132d28ce27c2a836181bce12d4d}
\pessHexLine{d58d4595017ffc39e34f577b949c5d57132635ccbe87933802bad951b0287601c3882c9705881773214c8586248d88cb4436e3163b71f68ae36c21657238d2ea89b4adcd238e42d3350615ed29baf1475bc12a2dfb39c0a150a2dd2facc558c15aacd902b42d218b5d0e9c13336af7f5ba75516169cb9255c417284602cbfa861613786c5cc35719553cc995abe4ca1ac731a1e10e046cb21fd8fb77e9c46d30}
\pessHexLine{18ac96709be5018e22b82300ce4a0e3a8a6b75724fd1111a6d008eb837160598b5c92653ad59802dff483df6e14ebba58cca5856f7b0d2ae4d36c11c2e425204b194f4c9957b5f3c87fc671396325761ac7e85c19e4a5e5158209f9b14168be2a5bc68040e471f046c309c292ec4a7b95aa9248cc52cadc0855341bee804efb98ce322a0db20cea67c26c37964a2f77ee4f63140f8b14c566504a1fad50901ba}
\pessHexLine{fb44f9c1ab6e0533dd26685c273d2f80c07078d0f7874321d1ee202f1e4ed1ee48502c40f6469d207e279e0cc00cb767a96dd48095715630543cd11c58a593a6a2a04b247a046cfd21d639245c1a296ed37c0d0cb6354dce5d8d7a04de6bcb928a82605fb5b85cd7f501fd81986323734b5f88b41715e7f17161324fca3d558c240b83c9df524c827960988a4c9660f00299dc649801342a9eb0a3c2e3ca1364}
\pessHexLine{b4cac2feb62061d9e85fb4e06179d62f4d8b2efc2c2c7d2c3a6faad883ed859fc6399afa8ecd52478dba886af86175f4ebaba38387118c99fb67117611e24ddd3b8738a51081038672597c64e0fa0520bea153adc60006aa677bd8833d23ca91cf75c8035ae735908012d23641cf9c3aa9eea953a98da077cea47c557c51b63936e8e8010e94acf323ad6cb409607c7c396afc2741e5a52a1faa04f5666b1f70}
\pessHexLine{10301e560f3e3ca61fbf74b667e78df691952b6d41a7f957cfd423d42a910b3c52f53fc75a1c880e470d50715f5f5d36e6c131f24ae73f6bbc7eec39e3bb7a98f438a7075cfcda23754010eefa73da823a34733c8e8f2535340578f46432bd427bc4921f7e45a36bf21d203383987b17bb7d188be09864dd41c71acf20a913210d410062c130b46487ba3f1d53d125367ea0a9c0efe140a44b9446fd0adea3bb}
\pessHexLine{4b78fb0f2a2ce1a9bb4a789d896aafd205bc481e2ae029b3e8389de38053aad70e1076b96ac687a6d703753fd8b45336d9fdfa5e243bf53d93f54ebbee5b214fe636f820f02930cf59676fc25e7d820fa27fe22154e571f65c90b68bfd9db8b6cf493509e6cd8175ddfee97f310f76bdf6c758f38e10061d49534c7aba2c113ac21230642168c4ba7c52917553370975741007ba07847a42107ac60a9e0de391}
\pessHexLine{693239c3527ec6fd170067e15a823d25605240f351d1c2d12cdcc569b8e822d1742103d86d741c2f92c6ed9561bea2420a7ab0040bf138c61cee26e4443f51e5bfc9b9d8ba3fac93007e54fbedf38bad4b9ef013837c4e74e47a4d720efa2f4e46c98fcf2fc6bf3402e112de4468d1b148a79659c904c58f2e7ea82e6b62093af44fd170877b707ca2b1cf1e90e51989c8a734cc97d81aa2f9f9d4074f58c5e5}
\pessHexLine{94f5087e0f5058cbcca0f2dc6e021115033b31aabfaf8dc81e56513d6f3f2c0ed6b275dadbdf9f51e19f7bf0bf71bb1f8d4d70e9a773a8888efa88b0f57e1910b9de355ac001ed79a16d886dc220977d5f69f87169c5643b5e73d636e45af1940f3011f76ab5f2693ab1c8cf2422adcab3747986fec56a260b51fa21881ab3e2a454898c3db18d1460f979982494d196f0234c76382bf90c6c9798c7e126fb3b}
\pessHexLine{9bb8d4f2f0ee45bf970c050821b1327176deb6923d43bbef38ad6e334a11c32a78c98d1b9b082d1e81cf39c9e39f6893f119abfa043c37b25473f841005b38fdfd41d380cf807fc4c5db430fc7d836e72066671e00cb3b4bd87111411c74a9ebc9142e3e21c35fc839d8ca1d240109978a8f66802cad6f3c44757c2faa902f0cd0f8d015e30e0d7b2d1f1ea7a8e536e8e9ceee921bb7310e70f4912bce3b1cf1}
\pessHexLine{8e1a1af7618ff3a1313f1e96d002436cd05ad957e0c2df3426a611bdb61bc1743fb229ede799a6bebdaac27c61a716117e7d4201aa6bb966d3742299b63ad82e63936b38d121e75837c5a12125d4ae5fc5c70c5b98e2212f0ab2b723e96ea78f7113c6941522d3c6d7764d210a632eff53986caae398ae42a8bc7862e7a7f01461ebf669bc14e88580fc229304eaf4b83792ca8ef0d99cacf27a4c551627bdec}
\pessHexLine{8ce169975472bd87e08c46407062bf2ccc0b24e4fb9e542f7eca059e00a4dbf219a76840e326a81e225ea648d0e6c82ad3e84981014f7fa5e101714175192c00f0d9cb614d7a4db1b995300982521c08271e16c3f1180ca5bdecd6e297ed9296a102f311df7d7b742d17da50759dc25488f4baeebb24b2590f67f6a854f1ddb76ced86f2a5659111e3191ed09fbde90a756a9e9176c8b4361d4d860b539d4162}
\pessHexLine{56cb029662f483175aa91da599b305c9dd01c6f2f7fa81f18eee17d28449f951667295839b513f40543a5ea5d5401f2cd607acab291ef689780d0110499084e53398cdd4ee9af4cfb14741862124f5ad36fb1859bcdceb27a97be671fbcd7f1e411adf8bf180700f59143265d5ac309804dc1adf832d07e3c0008261a77e2c191bc65f7786927a792090e8a2a76a131964ab6f07ca946cd6ed38e27c3abc914d}
\pessHexLine{786a801cafbc5db1dbc95574241e4e9e2c4cdac904ecb884ec0fb13c4891ee5895f001336e2a68c5769f72134887f93d50e1b51d88a13041436037d2ad9b3273595544b4e97f8a079f9d1e32e99db8f5bac71f461f9e96b8a7f13269c3fb2ae34f24fab4016d6688b9cbbb2949e70186640b753d71bda1cbe7c397c7ae45690fc1195a0390fac08de3f43e3cf4d88f0fddf848d303b6835fc93c253f90cb4535}
\pessHexLine{975f7ceddd7ef307fefee9f3527a91f2a2b5374bd35886094a2f888b1978dd4b9d6d763122380436e49a33c87ae915ca2bb6fb2aa50393fdab00e92f6d70151d2b9834e842bc8ebc762f794d127639707892a454f5db05268d7cb052bc397cc1ce119db1124e3ca1e3b36e0fc3798bbd776fe6fdcff5edb6ccf76bcafcbbeab96d43e6f75ccf05c227d4732b463d27d6738d790ed0212afba55e97ceb1387653}
\pessHexLine{aa064cde550f38f672ca816ac1a83d9101aeacea8acf310be79aea339742caf57b55e91c9366b26f41b3070522393f05077c2c44823dcb644153d3041e7de3b25eb771b1f76ea0c6210b7e4d0c433d172b73b9022b91b907bfe771b52050862e64b4c52e45bb2a6d5e80a48a1790045e0b7456f48a6452aa9c6bda8b14fb2b3a3567ad2bd868393636767536a4871f52f1f90e9cf403283b3f10546bcad066ab}
\pessHexLine{39dbc9145669398956770f53738e9bdaeaa3c62fdc0d1e9b3e0d9dbb5d6c7bd0df2a33ef21e33e3a2b0d114a7930e263e807d0afa17fff903cc1dc48941f3490b04fba9fbd199bb15a9d1c9ca63d62070ee8e53c111037c69dc24c23fb559e4ebe416bef4bc92805f70b2e1f4c1b6c87dcb23e0233c27e0ff88d296a175a6abbe920ca803dd8653ba5e3dcdb816aeedc3d737bc41be2fd09b2b1bad3a003a68e}
\pessHexLine{1e3f71b180305d0ba5f075246c0346ad45f5a5118e51b075a860ed2613168c12ecba3fe3c2c6bf187f111d9b9d7b323ad393b5007061a73570c6d2af4168b8808ee9dc347458e68cad3b60a859babdfded6f3a55d15e433edc315d1e9eb07e98defdf73e81e90b8d56b0770c73e2418c960cb0b80777f71fc3d52669be09926ae35ab58970a63b2c06e351079e9a76616a8134ef8dd9c0eec68b6e349ad31dae}
\pessHexLine{20702441c853de40ec2e1e59ef9c198983c138adf9dce0cb288d98993fab5061c23316e78bbb83f3a4791df7cea8a07728113615e6f14f3e704e0b727e9caec6f8a2fff993466247dc0bcda2fd8bd7a4b59dbbde0113a39b972dc0ec4bc66cb707908d39d47fc953342f3e9d24a1fb4972dcd4118e0bb2c7d24191f6c661b1a07f89567340e85aa81ec5534a60f5d1e633868960edfcb728f4c9661c13becc00}
\pessHexLine{c02a3e4090d86b3be33771349e306d1111d6169669ce6fe9cccb2a8c47a63b9781ac846d2bf310a7299ad3ceccfc450c505dd3dfc9d9442616626b728bd73f93bf00b6850361bc8aab42bcbe14997602d6c1681966b29381e0b70c885db550b3f7263a90b0fe0c87afd58b0d279a5fb02ae2f2136c62c6a8a1a7b9c2a21edd79166670c3b4e902d7f8ea7b5395c4113ab3fa87add182d3f89e1ebd27defe6d06}
\pessHexLine{a7953aad67419d0cb4a401286ff75bda01b9c06ed3ee5fce40f8882683e0e8d01456a319fdc58f77eff0f4bbdf0577a0b78c5f54739cc102837e69043d3579684861dd5e968f55a24eb66ebae774433bd70574831f09b3cf9cd58cad295aef37c9eb0acb9aba31101ec50efd697da8ad4f37f5796b539d8fec4a0811bb6c1aa2d88ee0196d4b5b6c7f58f7ed8cfade1fd6ceba4521b2828316e51eee941fde39}
\pessHexLine{bd4292d5c6df547c54231247efad741b60773589c46dfac55a7703b03213be0f9b12dc2afe77f44ff3fc3f504b030414000000080000002100a3985456dc080000c417000024000000416e616c797369732f515241434d436f6e63726574655069766f74576f72642e6c65616ea5584f6fe4b615bfeb53b0a78cea59255e143d4c77b2f56e6c34c86ee3d88bf6604c055ae2cc7047226592d2cc645ba08722d8}
\pessHexLine{de8aa239e7b240db4f907b3e8a3f49df7ba434d2d8632729b05ecbe4fbc3f77b7f495956da3876a278b1b5d2265f5d9cbc7cfd52abcc0827def0eb42fc519b55243dd9f9e9e565f2422a58cbcf8dc865c69db81056d726137640d5f2e65fd55cb9badc51451f3ff9053b6119af5c0d3298d8f0cc3d59892dab64a31d337acde6dab06bed96cc2d0503215271b3f594cc71b3108e7195e36e54c8b90329a5ceeb}
\pessHexLine{821b6644a61b61b6097b03ac37357cb24a1810585ac6d9b597640537d99264682558c5b785e6796404cf7f032bc5961403065c2a106e44658415ca71271b6199ceb2ba02294e1bbe10097bf271a478296cc533e1cd1fe0788e76211651a42ba118fd7d9201189675389d1bbd30bc0c1428e34c6e44fe4aeb555d21c1e94664b5933aec5e70b5ba08c6f6f923055a7559d50e2583a519f24451c38da49511023c}
\pessHexLine{61a708e6e72a179b388a723167e0010beb7f000640fff66f1fd01309186da4b009ee2685500b70ca641a3176fbdd7feeec3b7d620cdf8eaf011b0886dbeffe1b45bfbdc2cf1902aa8d28494d8a0e1c49d07626d52135319b801ac6467430208aafe46cba4f7c259386173338130b5ad915aecfa2a832b281f81c6a06a48401c597202273afb5d26c34af157be4306cfae9f020b1d708275cf2062348a2d43bdc}
\pessHexLine{e7b0be961650ffe17bf68cfdf0fd8e8fd169b90fb7abcf954bd06ddc8854dca4859bb1da4ab560a34b97276f8c10af7995d0e9459ed249466ed287238e41a8846f0dc6bc654bf9361aaa68910f923db8afa47549154e99caf91c294e0b51268024aec78c10666fe97f9948fbcac11ff40b7550ec40e0af204f461bc0e0cb8a82f435b72b301602e95b3479b4494a5e79ac1b44f39ce7b9c83f13ca0a303c17ac}
\pessHexLine{393a8ee304b47fc63e69a5525af683f2db8783b280b85a59d4d7fa0a163d73a2e7678a795783fa70e29eb4ab1504d36cf6dceb9eeb1a8ac3a8210b3e90d746bd844c0afaf57363a7891389a987c5f009542a6921510b38a7a5c2e30bddb0eab0b9d125ed965cd53633b2721f914858a892e80596cb525a0a1ad286d54d345400352c63ee77152dafab82aab70f5f146ba182b16b017f4b400b6b5a9b38ded614}
\pessHexLine{fc5f8b3e243e82461e2a3c0898d53999501eb52e6c2d6f1dcca6f779a0993d1fa695b8a921e87e44a560bd434cad064b24bbfde65f7bc5a3f151c2d85d4fa69936d03b1c4b3d4f2814c809f12a812be3164aff72a88bada55bc2e69f99c24632fd94c4d3d95b5f4cf64d9c12e9ae0c30f800f540c0d9f23a2ce96bf41456d9cd78b9814a8a0c3eb51225521441d92a3690c0f623ccd68ed7ab07c74d5873fbfe}
\pessHexLine{fd3e6a28a95f5480920a0ac8304102bab54f126ac2732c4d882eaa26959b38398eef1c598e97f04f845353890912523d4ff164f013b83065e5631904528258ec293d2bc50d70f69d2c67105acd00ddfbabe018497d898529a227722b08a1918f3d2963c40514051ab36657cb19e30e09c39a771e8c43d46a5b8dec2a84c0d887fa8ce22404673f52d0889dc29880a5dd6cc9d542dcc922b030dd69f166059231}
\pessHexLine{a0d8613d976a1c8adf0efe3335235e5f63e0e40b7362163e6757872ae3ec798c085065c4627d06b5882617cbde954cf932ff17365afbaf38b864304d94f1ce9041452f7d008dc260e7234161525fca0514ab2f447fc0495e62b358a3d2b6e25b215688a0cfe4b04f07f02203194e7748d60a42d7e03c94d0c6c8c0404536017338674ca261dfd6858bfdd0432bba7647c763fa4438125ec1d4969306f240c1ad}
\pessHexLine{3f1652d218d422c7dedd87d6cf327dcf11eb5e1e0c43a68521341bc1601474cb523899316f1b93bef17c2d607ac096034da2a0299c531d6ba76d98c5e50246e822f2b37a094d9e2170ac2a6a4bb3b4675a4a37682178d6d040dead7b01b36ff888686cbb0035fc9fec8574102d0cad6a7b8f0f98b5043826ecf8196eb595e2500d393a7ef6f44febc00934f64ca2dedbf77f7dac7f8f8333d0133094bb21d4d8}
\pessHexLine{d5faf1ebc5dee568e08c52c1588e55d91be919a63d5aa132efe2a66bafb480bd661de8631f7202c7b120e83ea2e0d86928511e4418827e0f956b8df1715ff7dd4da707f3aa17645d7651155b0e49bb864a5e0adee931b72e0811102c69d80e45422beaaae02edbfaa6f71274ba6f63afcbc3ff554037a74b0f1b8c2d31d6f36534a8a8483b1ee6d8b84d443c41ea937e3c2c270392f19795ff8d35c12a9da558}
\pessHexLine{18663b9b06456790b371a84a8f5a1d4fb11750571a77d252cf3c28022198fbc31c5c92da04b54e54f6e1dc7c242049c2f4e9af7f393a904730692d9ec2907ff4ab2eca7e24dc24bac5bb1762b47ec801b4d9b3105f064cfeffd9d83e5a5c7859d303963e02c1d3f8e8f8a742b0a7b905e3e0634c3bd606abc764d701a4f66463d4ee2f759185c16bf0f6d83593ee2107f1cab852d017fc040ab077a83b0878ea}
\pessHexLine{20bbc66123984060e401d385aa4b61383ee460ff006287f791aa8085825f8b62d04c48440aea522bbf86245a63bfc0293374d34df777b8847aa7d28d8b01f1c6c6f739e7f6ef1f36fd8993dc838975fbcd3f18dccfc54298df415e15d01ccf8d2cb9d9123b0cc55e2a62e3c7aa407d51ab9d4388d44b4f31df9123f2309ed22d0d9f93c05e7c09cb6048b4fec6c7c3cd10766c5d323d875edcc7cbe3b9c6ee71}
\pessHexLine{172390951a5f691e0129401432e151ac5a503f01d07c511fb0d0947afbfedfecc01e72ad6d02064ddadb75d775a8e51ce0eb7a0dde6d5670b7397cd003ef2cabf1de33c8f07a8277935131991e960bd0a9c994de44e073899ff81612ffd458a18e8397a05acd75913fc4d491a2820374b59237b5c0f38f2fb5712f351865e123850114dae84e9d7fae2abb8b19c4d142204b5a0903c61f909fe9a2a06eee1139}
\pessHexLine{f6f18297860ddbfaa90c2f0fb9c8b0dd8f36e0e12dbd48913ec3d7a8b02ae9b2d95e1e1f3129a80cad0a0d0031d1f06a9cee5d33513c3e8780784fdc365a7c33857aa7e749d096b469750959855651244e570494d8716284af2896577b51dbf3f852ec721fce754d4f2ed2c9463a7a0da59db4d4799ae1cde0c1c3b4c581ae0d50e3f1e7c147e5ff01504b0304140000000800000021008c837a378e050000be}
\pessHexLine{0d000029000000416e616c797369732f515241434d436f6e6372657465506f6c796e6f6d69616c447261772e6c65616e8d57cd6e234510becf5314b719ef6612ccf26730528817b1220b6163c40191d9f674db6ed2d33d74cfd8f122a4155a21f68ac2118903128fc09d07c843e449a8aef9c978e2eceec19a99aaeaeaaaafaabe6ecb2c37b68043cdd4c649177ffde4f0e8f191d1a915859858b60ee4ab2c8e}
\pessHexLine{e54a1c99521741b0bff7164c9702d25a059960aeb48203ad008ece602d8b25e4466db4c92453905b336333a964b101659c8b0372c1b4d132656a8f716e857330c33d38589199957050a0cd9ca585b1f07478c69fc2dc9a8ca46c252c5b884097d94c583073501821d46e84bb0feba554a2f2502ad568c0e52c15e00a8932a9535572dc471631eced079a65a2d29f3c3c3ddd06e0a4cd85c00a4c2e344c8476e2}
\pessHexLine{502d8cc574b363ccfb54309b2e1f5e88b42ca4d1b0e563ca6618d26de4c997dff2c41a338f2732f56b99dd0401e2939a2c2f0b5aea04698260c5ac2449b876601c8ce058ba02ae5ffc11f902edc1c38b5cc95416dd1a484d70488dee4009bdc0123144db0b6768ba961c2508a51714a6c0256b2117cb0a1c2ee68045b14bc138ee875bc1681c003a2a40e36be5f75bf24141d53af4ecbc1a9fb795d596a86df1}
\pessHexLine{f088c69558d35ab47cfb60f860102e995b7ed504404eee0da37bef0c0f0e0e06b4e06c38d876332bd373511cb1bc7675ef838e6d17c43aa108c2a57fe5d72fff5ebbb8820885e61c8533a6984e059f0a041ab7e763ac8d40b8732b57aca05633d8b8e0e34c66255f607ea357c58ebb982d19c1b4c184b9c36184ef1aedf728329958b0db9bd56dddee87960061d8ce66e59703e665cea3b8363f95cfc4e8fac5}
\pessHexLine{9f11600cb404176dc742ea4138a4e7191f9c98bc548c7a9af4fb9f2a939e7b47febb097cc9ea21bc5dd336529af026aeb0df3508f776a744c02942ca00c22f59818549d05b627d6f421c4795d4612c09aafc73b75d843d97d8b96a02f5448425da19e7b1d7bd51741d0c7be51c0092568b0d40a9e746f1bbf7232396e76a033efcac543e1fffa01448bda3359ae668d686b888cb5522e7f3eb5f9e63c49b66e7}
\pessHexLine{b6661f212f3859c815f27114c5435c2b2e906893ccf02465d8e13eacb8b04cbb0acb7e3090107c35dd7832ef308de7e296d2c5458eb455b5ce1c999ce83b2d4ab4e322351c0f0e62376299a6afbd875e537f8e33f41833d5858bfdf1f28d96e80e5977261484d3d1f83324b8f0c1a0db9858f2909c631677cc04a65f45d8ccc1bcd4f00cc69f4098317b2e381d7b959891d822ee4f8493bc14777a056c33f4c2}
\pessHexLine{a258ba530c3aa2398aea3db06376cfdb9b4d9967ced47feddebc69ef35f6761aaf69b75dfcfa26dd7dd3bc756fb5e7a1957858c629cb13a913f29410d587cbd1b84b9e7c34e611ba8b5d99d18c46555bdd3d11141da91798e0c2d2eb7fff561d0a3b06fbb6c1ebb9a001a9a2a311d0d180689d0d09af3b88b985a137124acc0b72516972b3f69aea819a350ca36edaaf1ce22a8b70f7f52ba6c1c01b97c60ec0}
\pessHexLine{1eeb7a0dfdd0d7b36fe6091e4f5a2c3ad481169d907b1644133d0e206c22d274e9e296e08603daab205d025d99a6427044503713dfdc63bc94ee88acc31b4103c87d58609a4817f2027da54629e9fc4ce44c5ad7dc50acf8b1947e2f5fe42df2a07ddba3e6a74975baffec89118b51a53b024f1713b8fef577784437a2aae32b24bde123fd83b72a35ddb962fcf4b72f7f6ca01241203f771a91b6f6b6624ad2}
\pessHexLine{15e3b7e720efd37a90d72fffaa229128ff07cec5a6eeb52a4a198d3ba2dab22690700a57973757167a3ff8f8ead27f4cbec08f2e6b60374f507175e961b8bac4cfe16052fb594e51361df4ccfb24d4183bbca80b5cf0e0e0c3f7063dfa8af0f2d55f87aea6031f554de0ef12c7ed87ef0f07bdc5347275d530d9526f131a4cfb6c1901f9f5f74fb44e9aa5dbab3ad56eead9d6ac2ac94ebfe001f538226475e6}
\pessHexLine{9d1b5d6d86c8d57884bd2b58ef1c08bb27d9b62e0884e6fef7fabf1bff03504b030414000000080000002100fe4eb76cc90800003f1d000021000000416e616c797369732f515241434d436f6e63726574655261646975732e6c65616ecd59cd8ee3c611beeb293a0723a456a3916460b1339e31b0bbb14f76626b9393211114d95253e2df36c99d9dc4060cc33026b724408e0be710c0c913e49e4799274955}
\pessHexLine{f50f9b14b53b066cc47b19b1bbabbaeaab9ffeba37c9ca42d6ec691ea6b755524d3f5f3e7dfee9c7a17cd6c43b5e8f1235fd69588b34d94c9fa63bbe91e1f459b2fb5dc9655817b29a2e937c37fd38c9abe3f5bf09eb70fadbb09e3e174551f1e98b261b8dcecf7ec53e4a79c6f33a94b76c93e445968429db144d1e576c5b48560bcea2228f24af392393980ce3a4a9a6ecf73065444651c1b7db244a40150b}
\pessHexLine{f3982575057259d96a7fd914354d6f939ad45661c6197f5d16398c828e293b3b1fe530589561c4d9671fbd78a14078aef75fd2c6a35151f29c5511fc8999ebff6854cae4550886c67ccb6e78b213352cf1043bb04b76ffeddf7d7679cdc43422086070cc2ed69e383bf8ad241856489eb130de831160ed9facf457a0097f1eae04281a31f8e75d8cbdc3a3b9ef8fed6e82d108bb66a4d99d38e0f69b5b9014e1}
\pessHexLine{2bce00824b066bd452a5e7d15cad6145c67721ac6cf26d91c6d6191889c234a2cd031234de90bcb1c623bff4c785af754a480f2b195863f09fbc615f6076286541d544512071cb80bf9cb0fbeffec2cae28686d597e02b23894a8fe02b79781882eefecfffb4e07590810977c013e7f3996f4d4c79cd620a1e0c1bfc62011a63d48833687d9cbc0a52b09ea75bd0d1ae6c4ae6ed4d0a78027feeaf6250ef6eb9}
\pessHexLine{3fb2618f716c5152416b400aa28e73b8f5d95e831b575071ec8b78c5c29a89fd0736828c856599de9281605cb10db2264533d59f6d0da1f02a51dcb0d995568cfacaa24aeae45552dffa2313219b946afdfe4ad854f1553cf8eb30aa692b67130a24ec221a0b5d71931f418250eef123257c440f1f65590fa3fd203e800aac33cefc1ff011e943e1884498ef387cf51cc34adbdc065158f18a1d629dbb38fadf}
\pessHexLine{ff284fab9a9708e0ddd76c3fa159c8a0effec6d0f5987eb9090e832760632cc96b59c098d8db81b889eaa4c85133c4a6a9a0c80c40ede44d520b2df125db80a5ecfa43edf2b6c9b1ca3f84ca09e436b5abb0826927960898d6e3cc9112318a7930edd9dcf2a7b50cf38a7950487b77dc0199e088112abbe53052710729d1476adf452afe0523250829aa255a38005817c63e5c07679289c3711b3540047551c3}
\pessHexLine{b9ec097b8e019a7fc5b67977c7d4813f9594c89e80fa98747beb35b4c2b5b04062a5600fa79af2e68f2e2e51e55a5cd3aaad2c3206404ce0088c03e8fa5849aa42f5465593054009769229bc54500e2c80dfaac8cdee135379c004b2d55bdcd384c3f1af7f42e80301ab94ccbcbffb41ff8011727a7cfaf8006bab5a422e1452a5a581a08bafdb338caf904e901878a83419f354b250baa06b7fe4b280391640}
\pessHexLine{d7d40219cf028ac4342b652ff6efd8d81eec4cb7230c71f090105b776d963aa1eada0ec730184fc7331a87f10addaaa9d5d99f6cb7e0c0a057a0c2d7a9dc6112a4eb38c631471a480c054eab6e7c376b6f3116c49536ebc5cc5f6b47c66ac613efc1977f94b8484520ab5a5e0299ba526186a49cc32f75b69cb62568a9e929b3803f9131dabaf9939fdcbaf3b333f6e265134a8821d410df71a999f704bea3b4}
\pessHexLine{89312ac894d3a26ad9b8c425206268389066e35fa5b40515a4123f2e27872c2ad7d60bcab3c5da9bcfc76aecd163acb2bb1f94c0020aec9c3d440cf0195362c2e429d686df92bedfb3dfcb0e258f0d41594294c0f8d9d5d2703bcd4c71dc1be27abe11adc30409cc622cc1c8f9932efd90ab9678141b589ab3fbefff654ae90f255c2526e6eb93e286cbfbefff8d1afa9d4ab4d4613926b21d231da48e04fca6}
\pessHexLine{a3b05d8ad3b04ab52bcf0afaae08edda1257905739022e2dd70b14a1dc0429b59faaa01e0babb488820e933045e86e149fea58c716963e61a786456de6c2005c71e8789830b79733b2802d7a4be7b3a1b5822d88f429a3dc33d00c90cd293a6e7d359e215c0aafa5df75dff1d9941e6e19565511ad8610fd51d890d02f061b912c66008a5102bd5257e07c4e97d836cd7994c40ea44a6ca1a42ecc5a7d8ae2e4}
\pessHexLine{80147412a88b18dc777604d8a5af377d3c33478dd78350516bcfaaf4a91a2d1b6ac73b41774c840b75acb671a2ee44fa2d570543ebcd5d4107c74998815b8373e6764ce8245a7bacc2aa3e98fe3a56ef0804904b5655e20c9e39825d4cda8342e7d6aa95331775c304dc3088b7ee42bd70d563abdd0bd051d428f1295700fbc1c93672182b052cb51f588f7efb1d6b891038e53cc4c07ec640f6daa4c9760b9d}
\pessHexLine{d354bb209bd0daa252b1d509ffd3434e550d90db821b36074fd918cf65ff44fbebf96fdf86061478c62dfd22047e688a3231e968b2f103370d7bc175367e579eaf3a2b072fe4e692afb30187202340579b0add88fb3f3a872027de59fe6b714e670caebdd6df4eff718f81d570a4845e3c584286b4682b89b804787558385cba13327fbcd0dd6871b2bd9c629c47f453a78925a1ea9f799599c8764dfb30631d}
\pessHexLine{ec5ae539bd196da3d3c78a0f65fe71b0a93df80f3d40066e1b6eeaf6529698f5b3a21620bc81eb99a6c3e6ddb90ca1fe7f0dc7d17c2ecee1d661dfa0bb5cfa611c1a8079e3b720bdf1d7efcfa867286e4c43b489e5d4c3a45aef72ac0ecf19827b506be741996e067867b8544a2968e3f9acff44ea66a0fb4c4af24b1e227df65a0db49ba306c0a7320eb222c607b2da6e6c14f1d7441de6e4d41bb4bcaf4e31}
\pessHexLine{89f1a03b2c4df250aa171badae7c863b302fea068359949c9bc8626c57b5c5094ba22100bbece288e821185389699687f57374556b63dd0dfd89b6e78450d7cc7677c3125b112a19c0202f6416e44da6df75fba5de219111a819dcb8370aa532a45bb5d176193e84e15fe8a8a632f091a32349826553094a00fa72a2d6deace8ac9da4ce4daa774715a7c981e7f48564bba5ce71ffcdd7fdc360f0db9215bcaa}
\pessHexLine{fe8301d4d3ac74e8b5779cc4642a954ebf3229740bbc891c67db6395d496e2da5c7d7fe6fffcce1c3d190d58387fa2fa80a713cfb9a3f72148ed4da97bb4e93634583d54db1dc5f62470ba3ee4525ee439df990e6f71ba38f279a8d9535be7b0fce4ff0afe0f504b030414000000080000002100eae58d68d50800004219000022000000416e616c797369732f515241434d436f6e63726574655261774d6173}
\pessHexLine{6b2e6c65616ebd59cd6ee4c611bef3292a37124bd1bb0a729125031b691731e2f5ca92131f1632d133ec197644b2b96c727ed63190831138390648ae0602034980dc93b31f454f92afba9b1c8e3423c9361c693533ecaeaefffaba6a5695b56e5a7a5e89626d94493eb9787efaea5457d346b6f25cac0b2db240dd477421a7ba326dd34ddb2078efe06774aacbbac006a9b2ec5a3129e4817da50c9499aae6d4}
\pessHexLine{e68deee639e946cd15985229cc35351b464a5749f0692ea910a62555b5722e1b9083c6a8ac93b41085ca04d3913220c8642df152b5a467602f8d24538bc6c8e06d271b254d4207ef0595282596a792ce5f5c5ede32432c5f418b20d0e0445b5b9f5aed7779e6d6a25ae8f633dd648ec7a96e6012ebf87c3a95c68c162e44758dc7ae6ae18e1795774bbf7006afb4862e9cad2f45a98ab56379a6ec71d1ac598c}
\pessHexLine{b1669c375acf92cdce68f143ef386b009fc0f2bc11a56366d5f5aa856cfbb9504d140446b6a9aead6f4bb1fa95144d3b91020a1dfee229ffdc2240fccf64dde6f4736c0741056720015ce0c9387b8360211a6557be581ad2868ee82385d0de7cf5d72f293cc5e3b98062706263c85240914ccea811cbcb5a4e297c079ad3e452b6ec211351788da863ed95ce249e16f80866f824b2acc1c373bc59a7477878ed}
\pessHexLine{b4ed8da4a393800839fa213e816ba9b3aee8ccc792de25cfdc0ed5ac246f4e351c872c6d9144665d96c4023cd1844926aa722af369fc2237712ca3305c1cdd7cf56d7410f2fa2173e4fd8809223050339a2446bd93377ffa96c5f4c961e8e6eb7f78ea43263e76649cd715ce1185b692e4792391e332831a23ea2899b067665d45199d7c600f386d056b3b8a7ad25528866b289f14b29a238499a70e6b4bd5d2}
\pessHexLine{29bd23eb68afbc7d3fdc9836d508a2335e4423c9dd4632b82110ad6e245605db5f8a9a42a65a818ac2552c92c3883d220bd42d1248bad8b38df445e522fbe52352c087fe25025221ec56817d58959c32f77089e07ea632d8de9b1a5135e407d5ecb25d959f4cddf1a3935d1c06b72dc6d9d2bbe136cbb15696ed2620f5282f5eff1a8fb5071e6ce45a218ae07df3cd3f3deb44776d5c5b2689a819127ba1762d}
\pessHexLine{1ec8ae878facfecd37ff62e83e2086dc79279a0c49d583f381056730464d9398375222dc15c98504d6b8d2c007e1ca2d0e54352d3a0b678ea291bf83fae0b73124a65219c32436cd6212d05359d800a45bd850f3ca2236521e4a96361552cfe187a7842b1eb18d0e612b9a39a2d3e3c70428cc2cdc326a1318c730c0498bc098ae7ca2ed5be4f9a1e63a697a2174f3c7bfd02f55fb5b06ad1db9e10fe5ac853f}
\pessHexLine{c93a9eb823899e7d2cdadd69297ae0e0e38bcdf1c523ce3a63fa9ae0643ce334b4d97637597dba32c5994b26c9a0e6e439051aece8eb2801d78fcce48c9e9e843d540ffcbc6345942873a94bc9b8e641e1e6eb3fd06a1dd3de3327860facd6ecce014858285bf70883c373d822b3335919e96b75b54e9e3d798257808dc5edb5afcb253fdd65e277d3fd77c4f923d0611f18c099f68239dfe5e0072e204f61f7}
\pessHexLine{7dfaeebd691e7353b1483d6905b681254b05a4e0a27fa9da9835e67727853f99963589b9446516d78d2a252f5fcbb5db45bd6671cabf801587a464bd9b2eb7dcdb87dad61b8872b190a46b73af4f070cb8e5d4a1947aaea8af7ce144c31cf266d0600685ce0e02683853a837859c29e44ce9355be22aa0a7c74b973984ec9c8b7eaf5d6a6c1e1e1f7e6eb743646552eb655ab429bf01487308c429dcdbaccd11}
\pessHexLine{3d3b0e0f8f186f22a7df11f9e7cf9f3117ae7283ae1b405bace98dc56edfbbd94c491db85f81acab66bac8fa42c242b63988e26087defcf9ef589facd3a930b0b8500b16f8bd7a0f9cffee3fce58f996b5dddff4ecc8c7705712479b6628ea657870d8a5d35e1e4ecde130fd24ba7158d96f564cb3a437aa95a97c9b1672d6c22357dbae1e5713279789f95ece4d9cafe33c8b5df796c5b342cce3bc8e0badaf}
\pessHexLine{bbda550b731984f484ae7db5dd55cab818df6de2525959da51ef100ea223cacdd580eb48ef3bc031eae346c7ec119734f6a646e01f680c99f752b5b93df97bdbcb6d3ac1692eaab9bccb627f08f66d594127963b1c6f197a19ec36fb6c43e23cebb76cf6ce842adcd589e9a9efa64e9e0ef781fbe112126004c7caec8a3adbac6c311b55e7383aacd29527912b01a0420adcdbeca5ac11c7ad1e85ee7cbbed1b}
\pessHexLine{14e50dd7f6390bc2d74da2aac65a15c583fadc5ba79473770dd081bcb611991b10b9d573b1b1176cf7d345c7f3ff9ef1810338169624f5deb827d7ba2de696c38467e723fa4dd560c8e6a1f7c54a4e3b1fa2d6f4a1effd78ebb2d9cce8e8318ca7622ef69630dc07dfca154031b2e03e26f68b882c75bc52be0aefc0d38639e26628dfb007ecb2cff69913f318edd326c56015efbe3a9d68477635e6ed9234df}
\pessHexLine{ae11b542423e34a50c57f1a3327790792b83bb91e91c7b18ef5b0f7bab3244fa2cb181dd529355b4bada86cce670afa16e82c144076039726233873aa1c7ef7fe04bfd6e255b9ccd7be88567ddcae8996bbd7f760dee16895fb288e01164b6514aa12635f7b779b3853a7b34b1d53222dddc2fab38c73fe96f8f917ab89df864aa66b3047c47877dccd18fffedbfde818798c5f35530a49bbfde7ce76272bda4}
\pessHexLine{effe9dd2acd1a5bd07a33b37deff0ded0a163b80dd0350170c13241aa41e4f7ecc774998229870f8b6cc361c1614eece32ae35ed27997ef8e231c45b7eb2f101b7383c9af43b7ad8194f2ae98ffcbeca62d73d5f4b3d665868b77bcc37de6c97101def9aba40f90e8f48a94aae5af79d6d7fdf6c12987ba4788d60c5a52c3136709af86c6e758b5ed775413b75c11fe04f5453f4e0cc6bd4b8c6565c72d85f78}
\pessHexLine{1b81a589cbb5978091ddc83681e4b46ee055a4290cc3e3ad3388453fcf5068a945dbca06189224111f092d0ef34eab7ba660645c8658bc32dd0cc536706098335c9d0fb05847433f68e7801fda0cc6c8403c8ce23436b083e7191eb771c40ab9052477cf027f30f9c9b70f62100bd8f823ef98da7f477dd15517d2e8ae811989c7e9be5e01d780279e9fd809f71db053e0d5fb3dc229dfc2ba470c2e0c785038}
\pessHexLine{ef12c00482c76175617169c2b7c5184282005316ffddf31f06ff03504b030414000000080000002100c27938764d110000c93f000025000000416e616c797369732f515241434d436f6e6372657465526561646572576f72642e6c65616ec51bdb6e1bc7f59d5f317d48ba2bad37116337801b2690651b35e238b615240f864a8cb84372cde52e3dbbbc290dd0064190bc1545fb9c3e0468fb057defa7e84b7a}
\pessHexLine{ce99cbcede48ca4eddba91c8b99cfb6dce8ce2f92293053b4d79b2cde33c7cf6fcf4ecb3b32c1d495188e77cfd19cf67bd78d7a22f791247bc105f6532eaf5debbf52bf6c554b051365f2430cb4653319a89888de38d886ec5e96259b0352c6552f048c8903d2ae063b19469ce78ca32194f62c0d39b036216a791d8042c2e7226367c54b099d806b02c629cad14de384bd938e19390dd7aaf97f2b9c8177c24}
\pessHexLine{d8d307e7e73566089fa2325b88945566bfe09789a80e3de5db24e3116b154913822b07f65ce471b4140ff93c4eb6ec69bcca8ad3d148e4392344b8e6a9cc2692cf1524241706b271f8282dc444c85e2f17c5305b107f73bef99de0b2b8141c24d1bff33efeafb6e0b918dd178b62ca3e80e95e2f05aa4005cb82f8cac508d7f57a2b2e631af97a9db32c6777d9e3382fd8f5777ffb867967f0f529079a801b99}
\pessHexLine{335ae1f77a9118330ec42f0a50a377058bcec2735114713ac97de6cd404930f6591609f8b66233f802f07c0426b305bb3be83120b0184d192d5dc7c51446fec042a5d2c1c76c3658a911a9c44663ef7857e109fc033d1f5d857dfcedc3ba5e9ce6054f41c586a6fb62048247a66e421c2064ccd96a393c63578a50580deb06ec720b6b473c17b91affe8b71fb3653ace92a8140b8ec5e958c8a1214fc90d8dfc}
\pessHexLine{7c21460790a609f3781449f8720abfd05ece50909f2b357b8f94fb906294603dc9d784c0211b21f8e1257e192f53b6d9823c89ddd851a4b3de4b79f1a9d82ab8b0dc67c5146c52800545c28e3291e482815d016b309f4931b7ec0dc12f6fc262853f22cddbc058853d6f1a17306625e83238c8b3b9601ba3c656a680a427bc30e4979acc2e0b1ea7ecfaa77f6eb6412e441a4c965c4622bafee95fb848c99ac4}
\pessHexLine{3714af868869188fc7e17cc180220070b91d2a6bc8d09a0e1228ecfacfbf995cb3177121106a22c605ecbf6040a1464f9c94c44dafbffd5330d4348192614b3a01f776c5805a410e68eb94af049b0b39015a608bd21e90bf449f333adc54b0d116f16ac9136064b31de48b24b612b30223092f1618c7641681d7167a1058ca21357096a530f98270070423c0a812167c2688d35f33e4e6822d73300c480de944}
\pessHexLine{9eca09f3ec2ac0192afe7ccdc28128228830fb51e0aa0e142e749244a0ecc640ca663d4b057b51d3586f21e315847c86ae3ec10f5faf59aaccfc9bbdfe803e5370a0a45096f410149f1a933e8f27a988c0889c54119e913f2286fd31953ed0860a9e469cd51f69654bc4adedeee5855c8e205b0ba676587e7db69e0a29d0c196851ac2b0898b28112003443b4cc304a66ccdb31a903c9d55061071f99da22941}
\pessHexLine{fbfa6001ab485897aca61bc4fa551c390ee51bb942d9820e87f6df96fa43a2a2166ef5b67c39c76d40bac6921f1f632c03702162d4cba610d3b45b13b410dc4b002cd84edff5b2d17486abc8b02c3e5c033a5b2605f380af104251f1f8018104fb662bbf326c20e21462cb66188b20bc00ec10e41ad03e8d1ec77071801f148ec08165a611d62e1cc8a81f90ac3b76973c407c2bbdc86415647808c46132a838}
\pessHexLine{d41494c2deff68edef51bdca281dfee581592f456e06d8f5f77f61f7e2e24b48310818adf25e962508929994a5006a9b3500409621007f9c5fde67ef0f2698b1108d9e05ec030536ccc69488d84cc399aeca658ac0faca950a0f0f2903ce3eeaff1e29534bd5d88ac614b879162d9365ae261a1eac362bd347a3badf34a97a800098f795ae04003094ded72a73990669bdfb2e443fa8a23a4ba8d61aca06ac6a}
\pessHexLine{bc523f87a34c4aa85819e8bbaa444dca84a16a481d207210a796959510812e831cf1a410e84117c5dea877305a56aaa2c3aaa57889580f4f13af6fca07d8ec984349f73f330e827e73e56b110de99f068f5cd4745ad3676557751f9c496fb1d324b14751b057a05f321562e0d829f1bc4af60067cd74942c234cfda038762564c61653a05dc182229cb3318f1300a3b740b11898a1051ef4ec37a0adc824572b}
\pessHexLine{3209a0e9cc8a22a5d3aab10c2ad48c41be7e7a6b2dabb5ea4ce57d49e5e05dadd1eb1f7f869323e018f10526ab100233e42bfce5ebfddd16d696424d80e36580431aabe1ad35f772f2bb667c5c1db05731e3da3125efe6d2aa9d77e4715d00e08aa6a1dbf91c8f2498c21bc7132d71ae789100042dc7750cdc1bc6f9399e61ae7ff8872e75af7ff823db0404581f6f50da7a12ea23f431a891eaa96283824330}
\pessHexLine{b4a225eb741e84760bea0daa20b9aa143755f1b59649770798e03aaa25586deac7fd35534eb86d4942b8e5aa72ec5b43b20a86f0cfc66dfaa6fe45d91c96e118c0c05f6548d76731a46cb8ae88cbe89cbcaba7cf55a65851f266a0d1093773aa0db64bb4361ed4440ce1c74566dc043c6eba32d061ec1146119045ad4e3307092a14eb866242853df611306c7328899acd28d3e1428a71bcb15eda384b95eb83}
\pessHexLine{ca3ea5b540ae827c154c57f6989558b9092e93ed439db69a2cd4cbd94a39d268861867f48dbf95dce1693c9f666bb61fc7002c5a7d646399cdabe6654461d75c38e506293a3cd1c6398ed3389fda1cabed7e5f695fd7db01053e228bb294d855481d77c8515b749e55aaa292bf4549c8c768cad309504ac034a49632b03b0afaf540a7c35cf78e66f023e42ed32e4b871c46fccea07920865233febef00a1075}
\pessHexLine{73d0b0688b9f2926eb4e132dcb22ecb199aa55870b5538dcd8216c09669d2a2c2089e450086c754b632a2f7cebbdda22dc161812a32c1acd1c088308fac930c0c6e2904db1100350a32c05b8514cd5109ee94a0f70cbde9b5abad6ce1e86d181b584487cca7e6cd3b3d652831fdfeee8aa596d008069590e50376cb30d4f8e8fe167bf54cd140060f34cf796062689e9ef3af82b516f024bc18503c1f44820bc}
\pessHexLine{63333bcd854aae1b3cba55ba706a3d0ed5170f41921bbd0a031b92a53a648a0ee3d2d8bd9aea754a3f536d1136f139a19f1a393aaea123356cbf493395172aeaf51d192aca57d4d3b189dfe6b875dcd62c41cc1b25602523d517d2c0c0104e2752a0e472910014119d435961a16cd880d5dab0aabd43b6ae7768b1d815e109fee8532fb182eac12b954f4bc36dc8a2d1447735873ab9fefecf96ea8baa0e5030}
\pessHexLine{157cf7749d5e03aa2dc2f805600e410360c443f805c1a114048cb130f4dbc67ca571341955e39498e98464f29369c19c6129f38ba72852c38a15124e732d1710ca0dbddd71cbd7aa51058f155beb791cf11d98cd88a69d7d0d435e9d6ea088174a8abb622a46286501fbee12ba10f57473bc0c6ecb40a4231dd874ef5f6c2000e4a5f9a355e38f6f1da3acde47200c639a65b8d73237a51d2c539219a2a0026c}
\pessHexLine{9685f869c8a1b0d36caaa4af18353d79944af0c9d0a4070661a280d3b564d4357642b51c27ce450cc208e3f465b9eca09b8e258ebb1b5674cbd18c5883251503aeb75a4b69acf6082d6a406d2b8f676b7d3b115dd831e5dc8d501dc513bcd0c636c51204f5b870a9049ffb941adf358d0f2a65c6b246eeae8b9cfada8ecb9cb774a1f3562e756aae57b9d7d10b0098bacac864f5aa49efc11011b49c78e0d852}
\pessHexLine{5730a8cc44a792c46a76f099ed6e1c8aa88e8522dd7e3cca7e6c7c705c5cc69329dd395652cf2ef7a6ea71a77f537158f16f4bf59e02b1d91f55ddbf656aba74cdf657ad97c56bb7e4b6581ba2c59f853af83f11d814b7930b7cf580d3a30c6a8c18dc4ce461be9dcf75c706d75cd20adbde532f3730746b97b20d630003846ac2ee5e7ff7b37f8bbac97d44838bfcb2ade53c02095f2d8534beedc90c3e60c4}
\pessHexLine{377b003f9267d0e77a825ad32623d81ac03d4fe8dbbff2ec456f003c17b391aec26d3b674e4ba8437a9163b30d56024d45400dd053f23272e85edddcb5fdccf9026d12e9d3878b71a22fc9e103756cf11591be68a5a6583c8e47eab94f9c536f1658c58067fac0f8ba074c115683bde17c14a3007b39d410a329a0a741f3be08930fbeb3c15a34af7463951de6ed8f360e31c1cad1b6a692014e3ea0219c752d}
\pessHexLine{07ce1c07a8c19912f345b1b5136525a0fe1f072fc1cf8219fe0099eacaa066f64b89e7b2189207af9e5b89c49e4a6b0f5e2de315b9c8903287fa7961fa35525f66ba468163c33cc98a5687390bd74c79495c33f4978e8997dd871d02f52a0c812b02db7e80974eca41bc3a55d591cb659c44bb69f4d5b476b72ab99a88987611edc6e5dcb733be9623a22fa5a65aabf5a0871cee63addabde9d00ed6a180e397}
\pessHexLine{17627be88a7db0ca6e5dee140b5f076e71ccf33c1b05865c1498aa57dc3594ff7aa6822c5fc19068e944de38dd1fca72094cbb435bf43485ba4199f3391de19da5e36592540ab88aaf5f7fffd74685d7e8bfa2745c90c02d6c70da8b43880e787e007e1e8dc721d5cd5d60bb31fa4e9f2f1e77eddffd24cc9a0a00c063b46987d8fa8c6e28f06c6d663277c6560df75585c025bd7b5152fc127bccf5237a559c}
\pessHexLine{449ce9fb944475589daa96518074ac7f4d9cbb558816e1be15330dbc8e1df87e509d6b4128e149803ffb81a631a0cd172d3593b9fd3ca86ac21b3cbaeaeb4a5c10f7e866b48c41bcda52b7ef86d43439b8ae324c39a21fbe3ec32811ea27ba46906d17ed2524ffff9dfe4a108b40ea0d573a4819d15052bba846e00acb18b76c35d41e9b4d911460f47c9b95d2824ea2f60ebd5a32f5f229bef1d6d5123eb1c6}
\pessHexLine{9d60c60bbad8e6b2486131d6f171ba24e895aac958a2aa9bc0c8c8b5c8dc06b78fee25d968761e5fa125e84bdedd76ead5f61c566bb59927555c5a45b04a51e65d05a6f42dab2ea7fcd1eb6bc9bae96d54c399569782adce12167a195b1defdabdc584d2b7e879b658d009d9b9fa190ebc1b51f226745419c21324c7f323e494845f8ac4aaefaad610e37e7796e24e3ed00cbe8d6aa34d4ace568c63cf28c0d4}
\pessHexLine{0562e122c7e444bb79c7565499e2b5ec6a2bde793670e8a81618688a6253e013e78b4a93b48e86b2de3bde33faed8745f684172e58cc87c39edbec7e941621003903431f0a88e46efcea2e38aac41e5876ec32ba67ae12405cff7b23b3597fc4610882714b5d5661530574d2fb220333c30737f502d288de5421b8afa293c68583aa178336550496b20bb7fb28edd32084de623656b7767f80971058875a0577}
\pessHexLine{1b40202fcab6f88b1284b6f5a0558b815b1129e95c38f28ac0708514697188a75cfff8f7b24443d5537faad492a729a1c7fe2a51e9acd04a5aafd645572db69a68552fb62cf02cc1171d6f04f3422cf21bbd24a797882d8fc8bdd6670666b5af6e6508ddf58f3fdf6979aaa7e4ac4e4e78f5a26f44eeb20f7083ef4ea3192478d30b87903b9daf1f475861bf3ddec010f0ad3ae473423c78bfebef792ab51497}
\pessHexLine{71319d8b221e511d9464d96cb980c80d475ffcbb2328aa9238853a0912021549ea358f8efeb0a3976413050320e835e9727e894f0ec7ccd0a41e0b36fb4f5afd6ff8cadd6b7b9f55d3f8eddb47f67c76dcef1fd923d9f187fd63edcafddf1c799e2a0aefe10b7dfbea2e040b963154d1c480da1702e3fde3939b3c315b345e41e93fbbd3f72d0dfdbaefcc9a2fa884edeb57f697c7d085d3a3f8fc53f8bad07f}
\pessHexLine{e50713d32c1ed9376ad1ebbc7c9bed7ad616b98fdaa8ec8c2a2fd966ee3bb649e72ba159db052c6fb9772ddfdb47face55f52a40e42406c7124e4e8ebcbe630cd612fce33bb7dfd8145ad5abccbc53bf8a547a305323f58e43e7ed23cfea4d8fdd72f8f08f4ffae6babcd34e2a84dcd050f4131025d00a19835671761b3b6d3615e41ea9b85636ac90dfb435cc4e1def40f2595987cd1c210f3e3cf25a4de1c4}
\pessHexLine{ee5274e00bbd494b1271b2d82f68bcf5176b9dbe696fd38884e66336d7f68f5deb3a76a5705ce36cd8332f6b94f0501dea4d27e58d27cdf86eb29dce0050050889af51e9d8ed3e349762213876132179626530c2bf0bc9583c9feb3fdfc59cb676614105cbe5561fd66be7709d62df307fd86bb0833d7e6fdaa92763db52a7a22b3ff63ee80c427d1fa71a3772ba3b84f59d3d4741cc39be3cf22e5500eaa3d5}
\pessHexLine{9a6c74730baa916c5eafbac54cb03bba9855c65dcdf7d6286026cdbb1efceb03a8120125feb7fb6fdaff0b504b0304140000000800000021006828d4b2e60b0000632a000026000000416e616c797369732f515241434d436f6e63726574655265636f6e7374727563742e6c65616ec55acd72dbc811bef329662f1bc28261fd782f5a73abbc92b7e25a3b566c2739b81814480c09482000610091b29daa1c52}
\pessHexLine{2eef2d9554ce9b43aab27982dcf3287a9274f7fc60060449c9eb4ad66b4b1cf4744f7ffd3b0da68bb2a86af6388fb26b918ae0d72f1f9f3c3f29f269c56b7e5254159fd669917f9bd662906ea37d1e898bb3687ad14f7556f132aa787c965e1535311b3cb8ff057b2c045f4c32ce22364df8f482c7aca8d2790a7bd90218b259552c589d702660bbe0acc4fdac8caeb3228a5994c783a93923b028d22967cba2}
\pessHexLine{8a45c05ec3ae79135531bbe0bc146c16a519f0bf6c78957221394ff8b458a4f97c209ae9940b316b32905615cd3c6193b466313c8fe1399c8a154d5d3635bb8ab2348e505ec0ee3f18e4d182c3d940ecd99357af5c485ec2ee5cd45533ad0783a2e43973b0605bb0661d46a22e2afe3b50cce2d345de5d25a4db1daf2380193f9e55c5bc8a16ec553acf796cafa002f07b310b4e533a48545db3f6572415eca4}
\pessHexLine{68f21a1079924b640603c1ebb028c9008b68f54b1e55f58447a0c2e157fbf85f87004039e5659db023783c1894557a15d51c909eb139fef26ec97276cc6efef4b73fb0a1655c6df34a621103cd7769ce720f7ed11ae0d661bef710d64603c60251f3920d83a84aeb64c1eb740a1fc8246cdff3d8a3f79b68f865030e382cb2d8883df0d87006b21310703c02a9c38be3112ceeb3e1e41afd248db9e76de52a78}
\pessHexLine{06baf4b039f4d881c30638b07e3a579c3ca241e4f076f2718f05ecd12671471e3bec88eba3d980405ce49c85ae816759347f0131f4ce58581a51db8c49fe4736c79603a4015073416e12222bd7579225fcbaff68e9ddce6da4d210cd0d2403b5c86e3efc8541f8fd964f19f039963443f2cb2d3cbd80031fa6782925bd60ceeb6762720a008d8811b252342d339beccb2fd9179a42cb188dc057f1897ed00a35}
\pessHexLine{1b09bac9350811907c599167d7ec0d1eda5767f15580d039fd17a5fc8901fdd8388826d14fe9c8222fa621fa8b65f27dcfef5b3ee85f3ef42c4e6beea379f544d68607dbf91d793ec80fdff2aaf07f15d501e0d44cf9b3d7fecd87bfcadf4f9f022c93a2c8789423006126262c598e81e9341280ef76133dfafa1b45d763277a8a2680a44859bfa93824cc98b3a171548f2d135e711007f5442ea1682472f318}
\pessHexLine{3c46a20be59bf22396366bc109ae32aaa7c96954479db0d07287b2769ab43994e5129dff590a297128d7b5dbd3b989117a6fc6a1eaa29b41a9bbb0ca3868763c825091bc134559f19940622521584425b10f00bafad9135606a87090714f6d88917a53c923622d68a8fcff690ec518e00f4816fe83bc6e7efc290e00195f49884aa87d31932c7c787401ff2088373ffeab07bd4dc8d9b1ef802813c446203783}
\pessHexLine{a84da5b44a145fc549d152de0172faa9f5ef83d176d60d14c41fec0410489c4ac469ef610729276b588c709dd8b4e8216a6499bb82f6a980b560adb17671bbc22da09d80fa7162fb8e161cc455011e79782ff1bc2dcea9bdf31cf99d17696e334b9c4d572dd08490072be0a94d564bb4cfc92b872ed87293a73f9e4b2fb5b89e1bae9b6415179e7fae24393ead8b2521b7bd5afe6c3fbf4d15bd8befab247237}
\pessHexLine{c36375ad24325635f6588518b519fc534a31496a0bb1b6a223a674c5f4966452c6a9c5a134bddfb634c9d2252821b5a5abf160a00d8aa2437597f9ff5854b58bf208c7db0be6681665706dbbf9f813b3d11ceddb7e714ab5c289ad1d863eedb1c069c7d052728f1928cafaacd003bc6fc58fec122a59fe95fa4b689f58c2dfc35d53177ff626e1e3f540940a50cb21b38f411d6f6200f9b5fefc2d7427a6f96c}
\pessHexLine{b731c1ae3d93b904c47f3eaf136f746d744ca22bced0f64311c089ebe790d90430c742ed29fa51bbd5ec632ccda13722b405a9448bef599e666cf40dab66995ac0cb13dcd523c1d2049f487db50c3f4d7cd4400b0f91dce77853e4f83c9472a9335b345988976efa10c531d02e16886f93cfe88262f446cc97eccdcd873f33c51e31005eb3fa17641038dde0c1fdfbec3bb8a447d00ad4510a375be53751ee5c}
\pessHexLine{76aa28bff069a040ad54a91a2ed554088c32c657115c9330df0317d14ce0fe1ab0a7395dfc094f60b898a4390d01c0efa195ace48c225a706aff6932e004ac3ac21d2356f5969f2d66750ab0dc6c880a755d51d54e8752724856b0486cb43f25787a64408cda559525529497481deb65011f0e1f1dfede24118cab5d29045a69aee8cd1dceedbe4752cfa098813741fb30945d2ad0170bddfae85bb592415c7e}
\pessHexLine{93a33fa0933d59f16943439d0976b5fa3c12ea911d84049702e80e494c99b25be4401075caeb09cddc4fc55a66d33db072713a9217a4e2156a7bf3f19faac4dd7cfc235bf9ac877844b8acc84594040c873518cf2030797cca73c15513bedadbd3ba5b250e62a46dfe29afd82e6232d3baef20a9cc2e3b2f180a402da5a426afec83ed936e20d5e7ba8210b368b9a9d559f30379da5d5d6eff36c20036f7a140}
\pessHexLine{9003da04e2b13aa5c461d6e42cc5f43d041453bb6b19a90c610a83cc851d9b986ca68fe5344a18f214ea3258f551708f3acbc6b083e3e02937c69bbc154058b41cc0a6a948784c0c54d156d6ed44b117d4b0c92499f664249a80b4cc1a8a1212271cc832af1d42e648901215e34404e27ab1f00cea5a652da8e262a793196ca13884f0074e30912cb00852f9031b863351876f53b0e5ba78746adf108a3cd684}
\pessHexLine{4213ae5ac2318bd0fdcc11f322c7e1c95a86bdf9e1effb965be059a479c7f459e288138c6ec620c8f60e30e75bfbd58e0c97ba5bc2ac96bb6cca095262ab50164b2008f14795ce93da1a15827890e3a103aaad90e5e6916a706ad08a5fb6a7e5973261e7f3ea7135579532a80b4c7d8a4e7637d2f965d352c421bf0c8b199e7142d811a97470f50203ca597545517987acdd81362996fd5cd868f7cd4529bf65}
\pessHexLine{94388404d5775582d5ce2d06df92287e4e27bc353d2986e31644d978e35e1f9b89004b7a08ad993f0138e17fead5c374360b731e2cca4afba1a4ce8b5a52b41c23c5128eec9b34dbdbd457f1983502dfe100fec1010ddbd44b99a2824ffff9b7c3f04e9703308f5f5d69feca01244fe9702b33aeb5c204c2f905cdfe94816f577a579e133f0e08740c89c30e347ab570103aec3d34146c38f0ca29dce62cb248}
\pessHexLine{0c9fe6359ff3ea659343522b9a0aebaee2a43a7f2781ae30741507e9f6db18904b8dbf56b2cc10dc33c9cfb45485aefdb79af698ea99a91e935834f5861112316f6101f73b31edf8c6b20676a67da3b68cb5e09978dfbd7d57bbdaa7b01dc18ceda89b1a0ccd301cab9dea52b6e900962aa6f0e019f4f66912e5736e97edadfdb66729a031b34498023eb62b04dcfab2b6e36befd94eb5b6b82482f2376e73dc}
\pessHexLine{d82cc8068a92ff8bd66e8a9129d3d2dbd0448aa675896efadb945aac125a56295c628fe9066625e8eaca1deb9aa7193719c4bb650ad1f32f478271803623e9c852e9aa3da3ba18ab91a80122a43f2b838354c5c1cfd437c80604be6465359a6a617d8a89792324a89d1b7477b06caed1c7d685175b303b86d5bb0a4f76c46b19ad9d85246cce735ec1bdff2d66c75c8f46de33ea91cc64e43dc34906905b4311}
\pessHexLine{35f1b3e5cba64cca93a39134e919147552e63b475baaba1bded874ef258a5a4f7e6e7ef8072c75673fadb648efe84ba28cca6a16247b2247d278604643252bd568884e244765369fdd9c0caf84ad8466a459adacf1d46d581966199b5acc9cb074b6add9686cb6480fc53610ad0de6a1f9151b82ba53e16df6d9297d6fe233ba2d45ed342af1f562fc52f21fed7f36ffeda62dd78775feeac8d7fd459a98811e}
\pessHexLine{ca90e8d1846efdc50466864fc467eb4bc89d0839237987d32ef51c9bae694a7a6afdf01b18e273be1bd3e3abdb8cc91504740688fb83afee257b0fef99fe40faf77dacaf7b07870697dbbfe455b5113acd67d8188eba494b5d9a87bbc72f5ec71e7ed7226deaa792a185f68cf437f5bf8482b1606794410fe5570a36decb254def77ae02dd0f481a3b7b80cece67ec46a4207ac9dacf4ebf65740f4fdf4e903d}
\pessHexLine{54c8f6d8f0e0e85eff10ea3680eb7ab00757e53de227ff829fb0d05c6661ff31fbf942806962465bd26cf2523e68cb5d4f02f89f47caad92c5562fdb94319c34e76ff4314db0ee895d5723f790dfdefb9e5f5b5fe00b264d9ac561e7207777b92e8317e5da1266bc10521fb42ff8e67afb571fff0b504b03041400000008000000210051a710eab3050000c50f000025000000416e616c797369732f51524143}
\pessHexLine{4d436f6e63726574655265636f7264576f726b2e6c65616ea557cd6edb4610bef329a637fed8b4c5342de2c2875475d04312b8728c1c828458922b71617297d85d59968bde72e903f458e4d243fb5a7e92ceee921425518e8b4a3044eeceff7cf3635637426a78c949b5564cc5bfcc5e4edf4c05cf25d5f4b2248abe17f2c6638f91bd67852ebf4e3623055baa719a5744feb82c16547bdec9f13730a3a43816}
\pessHexLine{bc5a83d24292050531075d52c8454925e51a24525019c3bb922a73bce45a01e379b52c28d05b2ad75e4e1abd94b4004db28a22c7dcb0e614c9acac8a692a49058d140b49ea188e4f3c4e6aaa1a8244971757573bf6d35cc8c2fae9898672d8ba7d67956c878fac2b410a3810532b6346152b96f415a9197a7bc96e857e99e75429980a2969ae99e0fd8193f013b3a7045df414d5a968cc2bd4e4ee674aa4ce28}
\pessHexLine{c1504c9e9f9a8fe771e41275b37441504ea2e7dd12c9ecc9af2b0542c119bc664ac3c3e73f7e037f8aaf97046382daa4024b11785e41e7d098e3a90937d220359c9dc3b3d04fc2958a2bca17ba8c44f714448963ca7b57ae72823a7bce81347fa5cece572a005fe003ea0bbf0dfd8dd049a7df446847ca34ae48462b15fa93efc269bc0af0e1459498c758b17b1af5625a217376470b974eb52f267accaa6862}
\pessHexLine{107a6c700718425d628c580e92f01b2a61a9a8b2d89a3389d16c24ab31e6c6da2320bcb057082fa9a8973193414c089179b96134b9aa688d1037b7d65b27c0c2132984a4b543742a5b0ffc7b74621a5f51ad195f18636f182a3b8337a2a0019c79809f7110c69d8c29dc83e17af8fdafdd6ced67a68f679c974260fd4de322b25a6098a06928d060e95e7a1e4bbc9581a9897eb6460115d5c0bf068c966e66e8}
\pessHexLine{c62c69efafcdfd21035a9acc6ac6dcf5fee345496e29340e11aa34bd2a85fb78825fec140d957add11118c7112d6a258564b5b268eec9654d10403b903e070164d7a4f01f292706c6c49e86f53f532022b24b5c4565d89466d54e05d12da20344e1ea9f2360729e0e5be64acd259107446c022177c217b9673fc73171251d4b998592065286fbfcaae07de38036d3c7d13d034a755b58155106b2c1184ea5ba2}
\pessHexLine{e37a59a5085ff733d77de1816fc1936698f7c264093b12310ddb680bac1a85d383809d0c1fb223a3e8e8faa893499412f947ac25b41f6de95ca8c4c2b810e36f1225e8c981e6b0e74dcf6578be3fc8333e0b6363dc6b543d401680a8e9827883643db12c61d09eb849e438e882280bfdced336d3725e791b500ca58ce03388fc913c3fd250ad8e1643260fa4284c6ecd8f648b52bb8c6f4e77df1d024661c181}
\pessHexLine{049006bb971692e86110c0c4db85ee92cf4555ec0d9c4153daea3c387fe1fa070778dbd6a7077606857cda75762281de35829b2d642ea45b36b08f239369f1949996e3b9fd04304dd8fadd5e625069c830694883c440eb46774ddec0e5708f4f7b953e77130be3822699f1d52703f3bbbd4cc55925f21be0ae767c6917303b2b8af39eeb64721a3c6d84f84f04ebd9c3e73f0334a68585ef7f75a2588e30f9f4}
\pessHexLine{ec34f28703a43b7fb18dd4c8df9e1f962c085b7d00c9277f32097d6ecf4f9ea37fc301536e0d8ef6f0c276aec472ec72778d64bec280f865e7de78ac5b20d23b92eb14d39fe604370193aa4e8cd95cb634398927c9a9917ad1d5938f4b7015cb46ac0cf0edaf98f738484d18510f17b24ef9b20eec5b65960a0457d0f6db2e033ba6f6426ca7c56511bf3c884d39894c13dc8f1fbefc5d5647a57cf8f2cf5e8b}
\pessHexLine{737b7c6cb7120565df666d70ba39ec5b5c75a1eadc7d761ada409755370f06458fdee1b2cae9c295bff3af118a6976cbf43ae8f3208da6c1642f0f6843d4d8bee654caffa312c3854a276d7ec0a606cfbacc8ca46220a51392bbb5f97c677d1b0c08b9820fae4a3f02d18e61382d5c0f7f6a3ded2423eaeb63a4c646c239baa4ed02bb33f1bfdae627160c8f1be5279b1c8e17bdcb6d3bb5c1f46b86991a8e9b}
\pessHexLine{e1f3e1cc5763996fed3acc25f7b8d0cd0d6907103707b7290da28243e3ab848b6e2851c405fe3dfeefe8bf504b03041400000008000000210099c2129fd30900008e22000026000000416e616c797369732f515241434d436f6e6372657465526573746f7265576f72642e6c65616ecd1adb72dbc6f59d5f71f214a0821191922c9735d33ab633f1c4a95dd9d33c78349c25b024b6020104bb14a9c69dc9643a}
\pessHexLine{99f4b597e9635e3ad3f60bf29efe89bea4e7ec2eae04483a6a3bd58304ec9edb9efb1e482cb33457f02861f18d14d2ffd5c5a3c79f3d4e9320e78a3f4ef39c074aa4c9a7fc6630f8e0de7b70c1a54a730e2ae290e66221101166f83bbf81599c065730cfd32564e23a55b8ae24b024042916090f2128e90d68cb87d74825887870859beb340f21cbd345ce103fe792e7d75c6a46d72c16a15037308fd9c20391}
\pessHexLine{04f12a14c962804fe932634acc62ae99484ff3cb58706550255b7288855231bfc79350b004964c5e0133dbb37495843c1ce49c853cf7e1de078304312412e0f0f2e9ab574d85d8d37f8ea20e0669c6137822f479f0f8b42835cecb3c4de77eb503af19ca47fb2fedf15e697dd4560c315a78940b152db9124101ecccd234e62ca15d7730905c4dd38c48e349369f7096ab1967a8e8e1d931fdb4002e78f08467}
\pessHexLine{2a8213da1b4895af02b5420b3e4bb2156239098ce1f6f77f71611df19c0fc0da6e0c1f8b04127c8fc422aabdc6e9ba7c1b847c6e09f9b1982bf812791a7abf0387b092db3ffc6de982c3f0d9724cdcea19812748f3f6bb7f20413f60523d7f0a11305f0be1b5164992f61a8a73fbdd3f8d24b4ff384a05da6eac750cb7dffc113e42f5218fb7e02f45b29230f910e62c965caf4de91575c20d05a4b68b4016ef}
\pessHexLine{c0cf7271cd1407a283eefde253b41c92216cb79bdc6f799e96f80d06efcd5a12cf9af46d24f1f023a10e66336bf2a8b8b6f4a23521c8404fbf58e10a7cb986a4b42a06e30ae3d2ba806125d4af7900eb2d3b3b2153cc0a07fffaab168e8444d7ce8ce50b72d6e2aebfe0eab99c3d81e309e1fa43b8fdf6ef0d3832721dac66748d31dac240a3d6112a1b1bf84ab3981130ba97909b309f066922ebda75a45530}
\pessHexLine{3ecee8f9b990aadc2b17ec295106284821fc783c9304361e4be94ef42680285c65063a2125e01418c80001fd25cbc0711af64658773cfee17b17389a0b923441779dc0ec06896264e09967f0f0671fda67a99ff379dcf4a01073b77a9c86bc69dd769c164988609ce4e8a7ae319b2f1547b97c56662b7c21752938765d78f87637cc70278ce4319e159c340e0bbf8091ab35e6cc513d114a329e9011aec69391}
\pessHexLine{0bc7a8dd1b3c5420428e843b61860d9877667fd2c7fea44dba1be6f8c7b2a76c7bdac7fcf400e60833ba0bf3b33ee6672e9cec637e768793ebb273bf8ffb7d174ef7714798b3bb1cfdbc8ff9f901473fbf83cfe9a33fe8e3fec085f37ddc1ff42a3ea46c31edc8052faea87adb3c60b27b11f060e8dfaf53dc2640a9690f85070d0a5b79579399eabcbd2b2bed2c414669dd395bd7347cadd7b6a24a208e27dd}
\pessHexLine{226dc75cd18e24d19d2a5532d7e7b86c9134a486b20a9cd43a35cc984e99da5daa49355094b60dbb95e1cb949ece14c373628f14655e1479518c0d0fedea6350ce8f58b2e0bb4ae90c988228eb82dd514ea5c68abab07a4baac1a1c6438a65066912dfc09b52819e55945768c1b3f545abd57b9199bf9d7db05fec6ab5cb240da6142d35a73f76bdaee561f7f2c8eda774d28d72dabd7cb683d2fd6e94f33aca}
\pessHexLine{56f41607d9da18f66d8c76d23be9433beddb38db49ef7e1fda79dfc6034b0fd530a576d4fb25537ecec355c09fbff66ebff993797ef24c71aff0f2cb1ded8c76ae3795af7aa5077a3ae8bc7a3879b550bb6c66bedfa422d96e8230de624c87f447876784b7437ca73f149d36ef74b447a7776d8fea75c0721dbae6d50a35ec2b0bc377aab52c0c2bb2fa9023776be1300a855a4e7a7a9fd1e18588ccd15d874e}
\pessHexLine{6b5564d85b87085fcbbe87c2c9ee3a4464bacad0817e610cb4f39ed451654a57dccda5a70219cd4d1cbc50149c0d5e2d4d9b0b86ddb55cf40de2d8b577a61a31623da95142d6474e0d97f68f5aef55cdaa25ffe25c9e11d12b88ffbfa4feff45f63d24edb1249c62f8cf2feb431aed104ee983d59026d58d0c2e519224a0662e4a7563905e59f733af7ac2562d0ccc20a195fcec1dd6a9da2df25c2dc75acf7f}
\pessHexLine{dec29b4b9a15603f921c8dbcbdb7bcfdc9b0c8059ebd141b0d369299d711f934f62171d878cc687a518614b92379a23e1b93e5fa5284b45cb5730e33532b42f009da8fb95b81f37cc13546199a4e6df884d410dce0a6576eefde5a0746d162178d8fe6822a740cfe4a619f7c74ea3995282ccb78121229b77cd612b503498fbfda298ccec5c3e992a92032f6ade67259cb599607b5d4ad1e7cb33dd6d170f5de}
\pessHexLine{dac9eac9ca2df59d919e61835cfedcdd8b6fba12490dd2abcd1c1b79649ae57c2e369734acbe074faf797e0339c750a2f1334d858b41b390c0372c5048b831cab6d397504f897d78a6e48086ce2079c6725430c2b345ce51ca357a33b0384637438288acec2c5bea31726108b2e5d47623cd6a12d11cf5f8a19e9ac9edb8aba66766a3a1ec436a4c79dd217cffe33447616fbffedaae3754eed23c9cb8d52bd3}
\pessHexLine{451943ce7a3c59bbf5502aaad685f1d576492210d4e42a560454cec0f4bc8d065a68b2d09f4be5b6d76412564793483ead17b089a1e90bf92a5df2b26661207dfb156c3ccb72226973a3b561a990c92746337e3ac7244c37ae97d8c1f0f0094f24d7a7804d55bf448279598fd08d12c9d83ad924985a6caa313d2861fe98526695e2b5a52892e0bbd7a6687da945fc851e5b521059a342b4844881880ac9ab1b}
\pessHexLine{25de79ed6572d39d3eb74dcfdea7cd8ecc5911b826886aabcb3b30ad85316fa563cbebfd0a4a5332b0868cbad69b11bbe610ad74e3d4487525d7f6c5de5f66392aa2c2d67c4b016cbb878743e969181bad34a8bdf9a22087ddf10bc0836ef8e8871ab8122a88a86423915635a1f3d78acd0485b4cf2d05d904081540453c592df712d7d5aa246f3a869d0c08a462a14bbdad9856a5bb4fb25796adca8907d0fc}
\pessHexLine{c2aa34a01e89b119b8db6b2209a253347ab9fe6cb8b6a55203aded50c21fd62f87d358ce205a7b68854b224a782df891875ad49be5c16b256a2b194c4de5f6740ac62ca73f2978f5ef0b977537739cbe56e35dd566b3485b79f6f6803e609a88faed6002d3ed943ad569f43f2dd63ec13e3f305f97c6292d6cd429b3d846d50fdf03f92bb69794ed6eb4b118aca448169810d1fc3f9f164e41595fe529e6cd68}
\pessHexLine{6317aa444926f322fd9bdb8cf9427f63d556e55f4ca9e84cc57c8e79a6c297ab1996eee24d474879ad1b374268ff6989b72e5028f608eda285b194490505e14bbb66e2a09d746ad3939ae36f57a1ba3853dcf4d43a9d2e57f165a155a23128bb1c0ab7d677c24d674f63da0ba75e5b36d235754213990c4f7eb2c1ce8e270b151d8d3a2af246b6cbb1feba45af45e593b562d7179e9a5b119fd584b2bcae36e0}
\pessHexLine{4c001ba14c0c8bc8a802cdbe60952250d9faff00eea88a806574ff0b2f0cb9c9f17f4f0f2d560768a48551742cd8d9b47744e4d1b5971c085b72bac2ecfe9f8a7f03504b030414000000080000002100724f2900410600000611000025000000416e616c797369732f515241434d436f6e6372657465536561726368436170732e6c65616ead57cf6edc4418bffb293e4ed82675d2102a481350b7ed290d5a36}
\pessHexLine{963854a935b1c7eb51bd1e77c6ce369c10aa10dc388423ea050978993cc43e09df37637b6def6ec881ac366b7bbeff7f7f168b52aa0a9e152cbfd14207dfcd9e3d3f7f2e8b58f18a5fd4aacc6bfd42b1a5e3ec3ffa049eb352038bab9ae5f90de8ba2c73c113a8245419870567ba5678af395371c635c8d41cc48d3c485052e08478c4e14ad645a2f1ac2e2a600b94948a98554216a0cc5100480809f2a98528}
\pessHexLine{84ae440c4ba9de92ba52f19229ee90f48a5de5a88b1589513667a488c7123dd3c2c8b36608058ab3842ba4551c8d4409481bc0a37da7600bae4b167398bebcb81845c17843ae3b8e2c7901e694820203ba90ec183eda249acafca6900bc1721355238f544e959469f042c46430533760b54eea64ce2bc729901d1daa8daf68ba21739c84a7805e540557681fb81308e11ca670770bc7b0faf0bb07c7a7a04c50}
\pessHexLine{594e14137043ffeed603f7e8e0ab27fef4cda17fee391446a9f8a2272b32e901f71c59ce502a4a9ca1e046aa9b9de1e5c1c9195d86e632a44ba3f7e0041538807f6e36c17b7772bcfaf087b7faf5cfa93ff3cff791e9d81ef74c5f5b6e8801a90d0dc0e1174ffc196779a0df61a1baeed410bcf9dc9f7928ac7f72664e7ce3e06747e4fad50d0ac9d83587332c06b2e5c0d09c9cd953e0efb19aa3854ca298e9}
\pessHexLine{0ab2b3963e1cd2873be8c396feee76c84091d8ca7177dbb264a3e444d84e5c6d4f11b828cad6f3b5a86e28bc5a2c4a9005f6e1eb6f591590f46851e77bdd8d4cf1727d5bcae52530b4a0d55f2a9990096ecea3445c47224d573ffd6822e505283b9bb494a2d022e14dd6a04da86f0d6c134266eebb6e68cfc881750e0186b4983cdf3d6ff888ab9fba2e71000c07cc0db864ddd0c85138c6f75e7068f88df518}
\pessHexLine{1412893f24847e641a6143157c1e2931cf2a1389d6379dc9659b457460eca2311136920134e3ae39962169abb528e6f0184e9e7e0d0a2fdb38628f575823bd9abd272a70da98f4e46877fdf762a596f0da1a4f429b0c6d930ca760d50e65f534a37b64f66527b7d34fe11b077befa1a7fa5dc4df45ec4aef359ee1e53a176346abbd906a1115f5c29ad28ba58e194e42747f2d1fb36b6264cbd5199b8ee503ee}
\pessHexLine{7b62b92fea63f32967a66f8c42141a67ac987388a8bcf17fd351a46a3dcec8765bbb5950295668e263796cbcb09c47be7b5f62770e363bd9da002609798d3fe06eadef9ca78de5c6b1369aeb414525ee796606289ee610798d8da7f8b513cc44ddb9664a98e5e32e71afd3a87b852bb95907c97a31d0658252973ac87931af327c28dfe2c32b96b322e649c8910d6524a76823c7e5532a714d3bbb5d42699de7}
\pessHexLine{e492e25a376ba8d9176e0724ac0d09a03af9d60b1aea0bf1031faf0f57625b66b8f72d4fd3178736d6893f95659d5bd461cef727b98cdf9220ba1fac1052424fbae5ce0bcd83a1a1ad5dae2870597f2f922ab3cfa8b0c4f0811d39c60370694cdb4c363329083cfb54a32da6b4c9a6ad741e50f6d2bc3534979af2b3d5ce5774f620eb7a311c86107c387c93f4264f5da4324f76ebeb8d7232bf57a8c605739c}
\pessHexLine{9875f6bad5649b5f2ef89c75ade46eae80467397b3a79b4b60b47fc92cdb9236966363b0ea297c1ee1dd47f0f23dc2d25854081c53ae38962fb63142e0542a48844218d660dd3d40440c387eb15f09e4eabd0e8fa602d7bbd3cc868e5c1440b87613221b84f7a906932254b2c06862756a0353db16895b80865e843db4b7038c35fd93f30accc618177d773a3178e0015dd6711820d5ef99ee644a27c3cae9ce}
\pessHexLine{66d660a2c052b2cd6de34958d062ce1e1284c1a0fcb21ddd7650dedde2445cfdf2979512fa260904ae49d4ecd8c4652c63e6876b96fb51e87fe0cfa6431e0043930eb07500d082e8cd89736f5d77dc26595b86e5206b6b6a8af9ff38415d4c9c09aebd7fd81cb5a8958d612b42d3116cbd6c3094c1a0d87ca2e0b0faf8775723917d118a7a9f3124c4e8520ba0e37bdf446021c7c6fb4d34f8104bd872ad3efe}
\pessHexLine{b31ea84b6c5d0cdfe37667f6f33d08c40890ad7efead075070df5df686e106723167a38165a61432120dc6093376685cc5375c04391eadebb2d69921ee5f13303176771510936dfdee88689ba3f5de982f8b3b26416e0f5aca70ec68cd6eaf3671801c879f1255b6897fda17057787006f27663798060d73b7a0f04ddcc28b84bef7bfd7ff0b504b0304140000000800000021002d113d5fc108000061200000}
\pessHexLine{25000000416e616c797369732f515241434d436f6e6372657465536561726368576f726b2e6c65616edd59dd6e1bd711bedfa798deed92f446a27f1008090a99b691028aab882e42d45088c3dd43eeb1f70f6797a2e4a077bd681e20c8656e0ab47982dcb76fa227e9cc9cb37fe4925212a5412bd9e6727766cefc7e33b356499ee9124e5311df14aaf0bfb8389d7c3ec9d240cb529e47a2905f66fabda30e91}
\pessHexLine{7da9c2326a939dbf9c4efdd7eb446a154c4592c7525fc8225beb40168ef3d1a3dfc1e752146b2d4328a4d0410441b64e4ba90b1fde441254aa4a2562f84c8422113a2c46a0f0a928559642a982f7b21c39a15a2ed705de194129562b9495a3401588528e40a4212047a2506148cc61894c4b105a8288630822a191c787471f39a94864918b401ac53bb64d593f36cec97299c21bb188c927e1b9ce565a246028}
\pessHexLine{5e5ecb60cdfa7db11669b94ea66cee44e960ad4ac3bac7b74e21cb7996337322ae3f4379e5428ab280f1d323fad922b890c10b9997113cc6c78e93a2c02cc9d7252986fe0c88ce71c462a1e515cc160a05b93338813737b9f4e0ed2b95967805b34b38f9145ea353afac951772191b769fb9668e13ca25c82b74dc5e196f5f67a94cf2f286be7cbd015411e96efffaed5ff091fcb3d4196c2e1dc01f37c70795}
\pessHexLine{d798d003375b977817e521dbbfbfe38b0dde0e440eef8c1ccf7ca0b228855d6874be10e9fbc2b7ca11fd105cf3a44a1b3f30de47d58d3d9e67e8275951fa0152c090357b37709bb0525cea6cf54d6a19b92fcd5939a0d2c33d8ed3f5a5a59e79c359db9b87e2f1a0eedb751ee60eb8afa8b8e4e942c64aa47f4ad532d3499dbc26eec8ed992399e3b06b4e03f2c3735539c6aba2b0e31ad15062248c37724406}
\pessHexLine{2cfd105c541ca6db4a9bdc7bce144c30748f9f1e0ddccdf0b1377c7c6485180cf9e395d49114286a03673b82fa13c7483e1b8e49e4b8238ef5b45aed8abb9f2bad7872a671657d8fe5a2ab8e9f59639e904772adae10bea08c648678853818caebf952ddb3fad070a3a7091ef39d58735e28843f424b98dd7ef3f7f1571b32c62626de40ebc9acc50db246e24a42c44eeb81329f9522efccc35aa66b55324535}
\pessHexLine{f32a290a0fa9e977a8e8dcfa540091e7f10d678f9f679b792ce7f481283fd76a1561152f6e2094810a254a3dfec41d9f90ad58d349cefc7a23e06d44c522af31d708da7c118624883e8c100563ea408fb8cf245b5d4872f06401a28404318202c1d09288f40652ce9ea61315be43420a49098e4234e61552a7b0c0165314d8fe4258aa6bfa37d3206093e9a27c940b44ee052501f79e2ad446837940a7fe0648}
\pessHexLine{dbe4b811509432a7e4c97dbec24851b662461d4a28d7b4e64ecc513c3e3ec3879a6c2699eff006410c9cf05916c167063ed8dd44b155d458d3437c34a801c354e6eddffec142c0e06a4b482d82d5a8eab8a17f37d88f6b78ff020fb58866d41db84f06e8834e91e4c448b70c14ce31c2efad065360c755949b051a7eb0d73645d8aafa19aa8d1795141dec97b2db7850621b2c7b2bed3e92e69cad58af7e8929}
\pessHexLine{5eb0842c912b51ab75c0b836e8934235dedd5b9d46c29d8a98fca3eede0bf90b938194616796b606aad20e437eb28e0931f0036cc6ba5d203151f78f311a35ce459af2fa579d226cdada64dc2a03ca1ab205f9542ae1f6fb7ffe7e3ec23ffd061903c6f87b7cfbfd0fc8f6af1f619d2eb338ac8ab15b7c165d1165fab5c5b93b1706138dba068570c44e57f2d0c8363c5811c3f9f0ae8a99f3411c02c9116c32}
\pessHexLine{c03feee44763223337d06030881b06b668f61476ea969c31f7eeea41e53b0cffc2737ae67a4e81ad515fdcc4196218e6830ad7f29548547ce33857422b26fe7a534046c878a6307319d0dd0921383a3591b416015320887ec0db137f2acb52a5abc2abc7fc0dad6066b4402f7c7c347c3a98f81bbf501fe4f0d96053f8b14c5765347c3cc8eaeb3192bc3124e80462c09098ef340f153eb6b061c61f1edfae4f}
\pessHexLine{6368ab4f3b3e1ab74e783a6e1df1ecc911dda854d99d708a08f7c529894307536fa9bfc3043e108637474dfa2694de3dd45f60a29d652b9201584cec76e4b319d01c82f70adc59214b1180de6acc75a9f9c188248c9ac329a34d2aed98102a8d69d9b2a175e3e18ce00c6d4c689df1103660f996a9652323dc82b776332fe0f609ee1f52dc306d1a569dbbcdc55a1a2e1eef1e3a74862f3ec01867ab31552925}
\pessHexLine{5a5b939a99a74ee43726f133a25fa7eacad2775dd99e56b11da7973416461d9145d535e8d0faf08ac602604b17a643d7b8e3afdca664ea7af178a265223e6b2bb6f54138175fd6043623dac1f83929614b7b6dd718bbf3b717c94f7717ad0675261ed4e8d16950e36d32b79d17def6c16651e83b969fdc21add6a107690281f1f9ade66b6b0c7d3b67a83ffaa4d9b2d922bcb7a119b0c7bace1cdeb5d7555497}
\pessHexLine{4491d214de6c7e07e7f49f388a777362c2f77190ee1bb9db51ac097fc1c4ddb5b60322d5b28105d8ffa6b1b5a9c6668dabb2036c1878b28b4baeda39ee714b7ef5e1c7b20354edd5ace39a7dc967fa230dee9592c6e19d012df28fcd180b38a745345174bf8eb747b36e14b64ab12eb7e6b5067b7d1564e94af7c979de1d83a07a35d166733a6dda16cfc184de9f5b31ba212777baddf7ab2499d3c10f32dcec}
\pessHexLine{11f63dbeaa99b8aeb650bfc555afdfc8d94e62f7340cb17d1414987ba5737b8fec65feefa6374606c17bdbf00bc6723ac300c2769b84bd7e2ae97d777921577b2970b7c1e259550a140472f70c56834e9df9adb5e3b5fad12191238baa46e01c37439986a37d1c2b7ad7dfe1b86c8df3bdef7f8c5b9fd42f895a6d61d209fb1c7f4daa5760b167eec0a51f377f86f07630aa1729b92d6bb73bea92eb3cccefb9}
\pessHexLine{5ec6fbbd9ca3e23224f5b57921406c159a38dd09f45729cf172cfa27d7679b6da7408969b68f8500f2da7f912502fbe7e47faf2b45877da82be9c691c715db62a7d6f67bbe2eb6ad45a3bfda5a44a3ed49f0b2b322f715c4dd21daad1493f8f7ac163e14f3725195c9d63a65eaa479f5ebf548efe8654b667fb5d841d996cb1d8bce0397d3b939bb1b55bb20dca3ac3aecedba6af697ff9bfe17dde1bd4e25d5}
\pessHexLine{2e3c505077fbbe2eac438b6d7f95b5397e46993d7cdfa9eb697bb56f19fd4bfb0fb666fa7bf87fcdff03504b0304140000000800000021008d4351a4b7140000354b000028000000416e616c797369732f515241434d436f6e63726574655365636f6e64617279526f77732e6c65616edd5c5b8fe3c6957ed7afa87d0896f470e8e9b6f3d23bb231b70083b53313cfc07918280225969a9428525324d552c601}
\pessHexLine{82cd62e0bc2d72c13e260f06b20bec7bdebdffa47fc99e4b55b178915add13ef2ee2b13d2db2ead4a953e7f29d53479dae3785aac4a33ccaf6655a863ffbead1932f9f14f95cc94abe50b154327e126daa5ac9d1e8e3fbff205e275294725ee4f1fd8d4ad752cceaf94a564245f94aa4a588f2a24aa412e52652a514858ad33c527bb192fb5000e1b252f5bc1a4595581765258a5c0a05e4542c3638ab2a6041}
\pessHexLine{b149b745855302112d2a78aee452ceab34bf14c556aa32fd250ce285cb70f4bc2ac5bc8045655e89ac2856f546cca35c001fb9a881890a798e80d739ef2416aab8121b555caa681d8afb1f8f72780b1ccfa578f9ecd5abb6145ed16e610f5f1557e568546c80ea4b64f0d17c2ecb527c25cb34aee563666794c3b462bda9ab689691a8aab4c847a3582e8049dca7a7900f7121aefff58fbef0b6f4d377f0536a}
\pessHexLine{9ed103713186973ff2d405bef53ff26012fd782f1d8d40f4dba8a29d81c0d64c799ae64bf18ea9a762c9d47e25ded542aff1ab91807fbc04174a1fc2305834c1714bf341c207e692c9d4221dbb9fb76209ec1199dab036b64c8aeb6fff021396c8fa6c0fa392682b45827bf51ed08887b4737c2be42e9a57d375114fe7112882f7d3a80a7f295531cdaa69b180ff8b24f52d8df44143445cfff63bd82093d914}
\pessHexLine{655aa5dbb46ad65b76c72e0f8fad71687a036f496ac7a324bde54de39730bece1745166b6982ba27d212c159a05397ea91ba14def77ffd913d5b9f87a92bf1e6795e85eb3a9b46713c9548ba94d962aad2cba40a8ebda3c3c101f442beb5c27c00bb0d065e80b892ed845884b9c5ac8ad25ca845864a62ceb2b743b317f91607201fb43abccde732e35dd01c71fda7ff4056ddd7d7fff26bd08a3097ff08f303}
\pessHexLine{58eafa4fff391a6d239592cd78689d17e2194e7f9ec772e7b76d868d89cdff51e55810b2cadec89bd569864a0ba442700b2a956508fea4f45d9beadb114f9fe248f16e2b6a6d3746e541c1bf45da7a65e45389ad1f56c5172948e5fafd1f440d43ba8b925d0cd98bb1133c6f4335d03c941b390f906cb896eba992e8f764f3609166e0182730b94cd79b833b29eb596b23ef52e316bc0455b9b79737e9e4f371}
\pessHexLine{5980b3acada5df654bd16693ed0d7d16282de187c0ad796d7703aa7829ab67995c7fae7714416880116f1e2915ed43f372ca929e805bc760901cdc775ec410051cd5387c6ce14f69ec69674174cd694cac92bbe2e121b8e3900f494c1b36517363498ee8790e3ca57909bc3d86bffc16b72f361836848781e0bfff5d7c19952b942d2c98817acf1c552712ae520b918275841824c1f9a1d9602064d7eff0f966}
\pessHexLine{3bf91c0e035e7b8b3a173b31fe4c786d5fefcd8c88d278f76201220b76b480cc20aa42a093cdc6a2d90ca462f6d636ca66c32c7aa47ec442b7fd53d514e820509f8d36aff48f464626c2c153c349b3e496f57ab5358a3da0128ed450c33bf23204c2737c4b34047e3ceb0449efb0b219495a7d9b27517e094e0f0eed383f773ec59b99d1c7ea1cac6fb66ae242b9c94098fac3f77f15b9dc81ee15751ec39234}
\pessHexLine{57470ef0f7bb20d969b78edb645d462631ea20dd69ba58801f205a4e9c2072cd5c5e080265a5a238d538aaab190b9c33858d386ae1256bf8713be0b60e9ffc9b1ba5648e7fdb8137803bf56a87230362b94157a870dfc9bad9f1c9be8f58b3ef9847e4a52f227807d0704ad22d3f504c1d9988878794f67f594899cc2fab644844c429824a3d04420d441c2d2a74c77ae3c01e7171c0e51247c0615754c62393}
\pessHexLine{2347a7cc5e4dbf72a2c09768a3439e10a7fa985cdd175fa708508173cc580acebe04a6599841719a548ab286d8890ccb689e8835b029e2145e56d99e721973ec9acbe9368da69b689f15510c7b34bb6dd66fef499fafc3b3f12ba4119de8634f71179ed1fba1d023c86c5a5e0986f7a20b3c0347149efb8e176a6b5146e7930d1f95cf6efffadb5f8b1da8595606ae9b04e2c67e69890bedbc811a79cf97aa88}
\pessHexLine{c34559f903a7d5c8ca076165e541e19c22a01f524840398f6b7294c0a6b84a2b76b0df883ccd30328001e907e0554b601c46a549c3beb655549431a4293b587e4fc6e6bb03c0cd67380066d2fef722d923f544eced04f126d94f7c334dc7b8c307c2095214ebf14481cd9b2122840ee43868eb263f4376027d548135b0c06238a41b383108d79ce88558207df6c20386eba8c278aac1e2f5fb7f13afaa387cad}
\pessHexLine{a484b1b4066892f64518f290d8c4825ed4620469b05201222e2585750e822d3a808b350d0897161f9b188af193e6f6c1124c4973a006a0b767ee7ef8324ad5550aca43871781b6c2d97dff5f58b488c04b47a075334034a17cdb45f3247d33dd91ce14fe0c2360bb4fac41e4401c3408164c6623172f94515047c12ad278a105f61a3f9544ed49b3603b0b56b31b26cd8cf358d738ac2b603a678c309ee7beea}
\pessHexLine{0adb00963af2c1002dc9eddf80e476a649b2a0e4db26b5ae23b233ccd9f5e9e064f916a7d13854bf15486e46e93b4d68c94849f08251bed232b255220eee5e1b18b0d0d635c46398534eb17a15f987866ddd6133df2e4eac53b1eda2eb02eb7137f4ebe2822e9598b7ff44fb02de2756147945a110863778cff0abe580fb6431f060075a77f9b805d8abdb147121dc5cd06363db599bed1954ded3ae876c162b}
\pessHexLine{747a0cc0a4fd7a3dea85eb8d31cf5b582fd8ecf56fff0c56db58ac0b917a0a640092f51476018644a52979b6ca30481b94ca55ea62c181b8cf6880a189ea3a5df78463f7fd4caea94be08f2b5d9184450d1263a56de7362bc85ca828d38735d7efffa09dbc2e09e3ab235927cf5a992c71d72468a6685d28ce48d850937527eba983a4c6f8a38dad53a921efb0e9cf2ad75196055cf70e8093e3ee0c1e77e653}
\pessHexLine{1df1eb281bb4f303c69bb46c1c19f005481d4bf4a49336d2ff2decd8303869c8e6f55aaa743e64ce493d7200c309965b772cb76e59ae5e89681a2711e0ae26ddb737a7e19f59a886aa4df8cb80c881747285793940fb980d7549f0cbc13f4b78af93ec9d65cf72468732b250e80d16c7f30272988a220b2b8d665f2bcfa4a59cf2ff7c53b6e62d4035b06a0cd65915c5e3f472b81867b8a119b011de38cf9838}
\pessHexLine{c4504e69458e8c6acaa23fc4b54985e88f24d4ae46e02e7ae588ee743068a3be7ab6535665ce9541ad3fa4c1a4ec7e6fccc7ebf1ca4906f4e4852ad69c5f1f9e8f276bccc625708b7a846ae07b2340aee86ca3ac96ae5b3c84850cab069d6b744df30d64e7c0eab5eabc76379cec6bf2e0cc697d561bb94841c107bdb2b2eefbf32917188e9a4e3d5c96eb14e6ea1b0a7375dfc27abeac29ccb54a73d396c308}
\pessHexLine{b435647281d9b1c40a07fa8a4b631a3eeb7f37070a48ab268e9721f68246ffa826f16c2b0107cc1309acc6edab5fbaf355b2aa1524935cb2482fd31c506beb1e174b14007354515f26342c9757e67e98ee7801826475cc4a84f7bc3033021fb34e4bd22c73d1eb163738a6c3b6dd0bd495bd54753184060e0da671d09439ac0eaa0063b81b76684003f93b2c483814a6ce409d9c7fc37e5767e09c660d660d8c}
\pessHexLine{b4f06cb1200ae655e2992f22e3b08dad3c2e8a8c4205bc05d4a26f8cec1ccc2441fd27ba5a300864e0df65b003430812181ac8b75d44b36e61196d29cb4e0d7cc52909ab573d03ffb36c1cda06d03dded663c9cfc1834edeb6123b9f17916bbbc184bcbc9ecc8bb7aac3284f1d7db444fb69f58044b11e682b1d90ebf750b16f63e2516601bef80da09fcb2c2b1978a1eb3da67f5c6ee00225b8955e2182dfb4}
\pessHexLine{8b618b54b14fbf05e1a184a243bbedf12dedc015a1aea4525983bdbf918f3b0a7da41132deea6617e3fef2e013d79b8bb1ce4ef872898e8cb6c7285578a4797ad5a6fa0344c310047ea01b42b10357786dfce0a172efd70e641bec291ea063efa832de05759e3df43cf511dfdbffd16fdf7dd2f928b7ed410d5fa3ab8d2d6d1626d3a7db79700ab9bc8465145d93376d1097496b1cf74a40aa40436dfa5d495c}
\pessHexLine{dcde09de3b43a5d22c80795c4666a4d6ceb1c02b7a081df817850f5c5ee32ba2e69509ba40de8e8e7cad8e8aa655638efb5eddd422b1eab448c0c74d5d26f47628e962adc046032d1b0f79d53f83f4bc36377ef781beb5cab01b095cafd66f7de3349f34666b55fe980235796973e1783cc2d88ac2ced5b32d69d6164d93b5e9fed9217d4aa2a16213db173acad3aa4d892e36a1371d8e0c84a3dba5360a0805}
\pessHexLine{078420591e0a07ed49a7a7c3dd64787a6a1ecc7616e54dcecb47c6631463ac1313e09113c8f8d273e9d47793e5647420d29d84e390206cca94ece41ec9b12512c87a641053a343e6ca26caaea23d36b8adc17122401611622e90987b370411c385476551abb9b4d73e438a8b7d60d51dd4f6fadbdf08769fdf05ade4cfa610bb1f4471d3eaceaa8bca1460adfc0896897a0a40d8a5412eb417ca444e17da9eef}
\pessHexLine{0fc5870310734d405cecf64e226beb8a789e54bfd1519378f5ed1ef62db9acc0ca7421f2a881b66e27689e77c0246d59f33c3ca3ba1f354abec68eae9f83b5bce46e4bf12abd04c5759eb47b63c8b25ee305d3bb2b91db28ed364c5691ba340da73138f7b250e26d5d5429014af113d8608e2d346645a4e3e5f77eac2f73438e67218581b5acd2397c805852a588bdbb0421903cfce6d02c102c881ab3510c63}
\pessHexLine{9aaf33607101083581452fc639a625176378f8804e3896f334069c73942e053f00535654a059f32296b015d485a373ed4efa4c7ce28bb316131cbb86c69d9fce2c84e4011a9ffae293160d96111ddaa70dc118939fe90115785157e29dd5013e5973908257fcd45de300104452903429bc22ff40ad6281916195e6a1b87eff3bf138adbe066bb86a6104254c42aa4102bed29379b9f1d0116f4dfeaa87224b83}
\pessHexLine{032df850cd60cdfae0784430c9db66acd9dee0606ffbb1e9286bd7dec938a9f0714462e00b6111b350eb444d663db8680763b7af333466b3d402976ea0cd9d160e5e6cf86f24ffc86aab1962de72ba9317f329eaa6a3bd0ffc60e8f1d9f0e373ff30a54ff4949e813c38f4e2cca5d67b7b7e68dac1853ed5f480b129f65707584b06475dcfe517af83ebf7bfe79f9f3eaf64906c836415242a48de4e74a4ed1d}
\pessHexLine{13e60841ff29f8c2e0d4b1e032267df84f752771d6ea92b6890e027f04fc12340d7bda58356d646abaa9b9d8c64d81e3cfc4cee99b5f7152d049019289dff63fb05c9dd5e5cfa9571fdd856afaf23b31e5ccc614c88131c71df4e3ec1cc26201922733f43b2b1aaba1255b1e4adbd86054e3f53dfaebde9961c565609181689fa069750314900b33ccc3725fb71ee1f73a9cb91bac97eec4026cbab2dff840b8}
\pessHexLine{a3cb598094e20c4c1bb2af08322c398a0184e13730e6f01084dc7ce50232fb3403a8faac9e67e0a501ad93b3c01e9588ab86252908e26394bdcc08c9da4840fcb784d2fefe84eb861c39b1d6fdb3dc3b50237cc26e266fdaba509d40cf5a27e05d5d8cc19333613d6ea3a8a3cd73958374c30fa30d009d1829e9b18b344fcbc42625d66192d431bffde219d20b33a9d7f0875ee186b483775ec22af8b27580ce}
\pessHexLine{27a30d0f28b8035e6bd4e3de8f03a4acb9651e5b1e94405b2b72a2b8a60c796f7b004783a40ea30375db2b2c6560b68d91d449bc157e21403d3cff053e5f50dee2b8959fa4554981f3c3e36cc7563bf7cea43faa1bfdfc1029b622def1e1e0a201a5dd3112a286ada964d355c5bba9f4baafc0b0096a66447d7176656b5511151ed7ed1d3b1ad995a2ea5417c59b75e0706f43377bd1e1484edfcb3a1ace6db7}
\pessHexLine{48b5def4d96b39c0617d30c99ac753a7da07b63449d70d44b235ab6940550e5be14dd8ca914cec601c2488e61ac0a104ee494e6c2ddc95d2948f30e8665b4e389a92146d44d0668df61680bc02e47be256cc1bb669ce53f0d930cb6c01cd14cd506195455dd9f41825ee8a63d0db1d94bef08cc69d28fbd5f1f5c8da86a1b323779df57794fd30bde6f6adc32d6027f736adb7ae5550839607381ff2efc360de}
\pessHexLine{d901dd04627df63472870db7b9f8652dc0e9ee7178ada96d1ce1a8d091fd77713cea6230a0ca1307da7573b8b96e39c43fb4e32d365cb3f29146d86c64a4ab10adef73d27737f1bb9c038f915b6e81c2eb6c861e9568c53e9cc851ada2a876f86b6a7ced981595f8308cc2e5fcb10387b43bef85163d81be9bc1bdea3c5c97967d86c72902e306d1f19652dfbdea72750897e70887c552d88ecf8f388a31ccc0}
\pessHexLine{15c302b2b066b08e2af4061f04f4134f22a881a8f389f9da6e0f60e2fd28005215ed9bbb00c48ca6d59d4ba1005746a64fbe55922b1b10a9bff3fbd5dfc1811ef97636c9f8ffe9495b50d9390abcbebff36940b0d05851dd7c32ece8bb9a60a48e6b32e92e89b13a7d6c0ba1ddea889dd6a19bcf987a1e98d61d4ebb3fce5e73b9a3f1e6ccbf9d6e0c25e2acb747cd8288145817e20b7bef4e3a7693ed01d042}
\pessHexLine{f9eacb16eab2a0cc939b509cdf06a07fdfc0bced9774bf4b14c7b062399a47d9bcce222abf43e29c96f88b0f901ecbc076c10c36cd704f0c7bb9d69d8d51b5a656f94339aa1392b3d4ace4dfdc60e36d1747f3b12b408e30e0ac97d42d6c52c7035772ffd8b44b54848f3ff206ee45015be385e9397df885770506a00998af48c1fce1901f72275dc770964386b3348633d84c71efcce13b2151db44123f7553}
\pessHexLine{a0348497fe2d72d37e69f7687e8a3ee729c5fcd31d164d7cda4f5e9f6abbea2c667a3c361129b5a703b5751cb63fca3c39d424e5fb7777956e7ada7887812495a8bd58198cedf8aaf1a9f9b66e306a17427a4c19a9619b8867fa2b7cca8b16022c034e3c51d6c9c311344c1df7af832a6473d4f6e63bf912cd37d9127eb0455576f687eecbb7dc97c12d5adc3b219d2e96eae45fdd918669f945e577da4c44af}
\pessHexLine{6506ecf89c2dd84967f8fca2cd4b1ddf7513c9c02f085935e36330dfb51956d633aa18ebdf46410c62f5181183da68da7e3319149417eb31381ef43fc37220169a0e7ad33bc0c427ba05e0b1ed48d58dac4dd74d914becc1e13ece76f74aa359c8e499915de59b537628ebeeb0aa1c74ca07151d8b85d8f49317392ccc5f60eaf4d4188d22ad09cf02fdc379d34b4107cd2db44d115fa72136aeddcafbde12a4}
\pessHexLine{6ac3ead36dc11c431d9481174807e44222a4d865e392fd0a2e9bb1f631faa6c469496d6329f40cc9cafe8615b7bfce78eba11498d00ff64e97ceafbb3060819df0d4ed3104b8f0eaee60817ea5127f7d360d865d78d347f8ca96456f13668fe3d3436b551fbd62153db0942b02ae09348b79eecbce7aa6b790779ee23d08081dffbbf17740fd0f504b030414000000080000002100098b99d3490d0000cc2b00}
\pessHexLine{0029000000416e616c797369732f515241434d436f6e63726574655365636f6e6461727953657475702e6c65616ead5acb6fe3c619bfebaf989e42ae6926129aa250a2146b77832e9aecbaf602392c0c62448ec459f3a1e50c6da90fa08722486e6d81a0c7f490430bf4de7bfa9ff82fe9f77d33c38744da6b671771449133dff3f7bd8692f9a6ac347b5af06ca7a40a7f77fef4f4cbd3b2882ba1c58588cb22}
\pessHexLine{e1d5eebcbc5193c987c73f63a7655d689130458f8e3795cc055b5765bd91c59ae914aed6297c0aa6383c59c2f204969755220b2034a98492492d98aea460b58247cb1d2dcf05577505df13196b59e2e2901d7f3829808cdaf058b0b367171723f25d085d6f269372230a7626af4bfd348e85526c5c1bf61cd4588bea378227992cc4491d5f090d4a2aa1a3728312b09c6fe171a597826bc5a61f7f84ff269302}
\pessHexLine{e895f9a6d67c990934042e9e4cc014d75c0b96881593a0f4f6abb2ba62de359bb3dbbffce0c3c7175269bc66b75fff1d3ebf63fffb077e4c18fb237b7dc9169f31efa360ead3f77a3eaf15de922b76bd58d468a3029fcf7c26322560116399d04c7399b1f9a2c3f21aec4a8f3d7c164e8fa6015dcc8e667e2b26d02b2b919b7d9178db91d4dbaa8eb428b9d7a5be557e385d6c552893ed4b900eb92f77c01116}
\pessHexLine{d5640c58c26ea44e499302e4033daa55465fc1078ad520229329dc274197bb28e64a28839939ab17d774ffc7ff32552f418c9abe32a664be61af1b612e9b55fdfb814c0314df481821cba8102c22fac10b11aa5d9ed397cb318310701f6693d9edb73fcc9e805d3251ac757a34fd4986313a9545b6eb2a465a19faa4d6e5274c6d32a9d9a79f7cc6ca5cac791f88b0e65a407c7b158bf98694f90e94a1e89bb3}
\pessHexLine{57f0d100d343640222bfe4eaca27880edc3e44eceb4b07d9ed7cbe55cea508cd180db02ab3acbc6155a8e4ef05f3789254189915db86539fd2c001949dd0466692756b100dc11087d3700a96a64710131619b8ffaa1f07c08056cfec12cf8b4bc843962c3ebd0aa7c1369cf9f3b98994208620b9823f1b2f3ff7692bc69b0b265a72473859d9a36b9e4196bbcbec1d44f56c0c0e31d13b68061b7a2b9969517d}
\pessHexLine{09f7bd550db07266ef18debbdff240ccee3286ed98952940133bb09807eadbb8472a643d631fc88a88a507237e8b2bda54d041bdd5df60be5198608f01ee129749026d1420f509625f14a8a3da77c2b8d9c7010f7a4d2c460d40f38d84dc5f21b53007e2675599842ba57d168a7ca3777635703fc4339891e0ec090578d20024b8402c7d787ccc5e754b21f99c8aabc25a4975b2122b518902ea615b283f5050}
\pessHexLine{60e51a2a6c36595221c3822b2ac6218755e20d94a8b62497200b22022aafa97954661d7eadd1a82054809e397bb6e5b17e8ec6f6f74d49d5ffac44837ef469d500d719de2c062aa1bd13ea124d8c181eafcc61b31dc16bf8595475c0611705bd780b2e7412beaa84009ca05b22f04864788242d195d8a96053890d07e3228e345041319d1e082581ea363a44d792471bbecb4a9eb402f95440c683ff862a7fdf}
\pessHexLine{5669e5ace45df54bc9031381d7a20f0819b8f9842953823c13f047b327b0fae817fe4fac487bf1493140696c3126c9a3f27fcaaf11db60e53964a2d9c22a316d4918ab8661bb3cc65e94d64392b73a2ea83e183d5975c35eab14b8c3cd45c4565599b321ffa7952907544e0163c4224e79b10689c76bce6141f106aa8fdf1499d18c1e58820c553f1a2602f747b63775ca55aa713ef19d6466be4150d4d37f6c}
\pessHexLine{392e645c0336fa3d5c6a3d620de65a34f485d402e330132bcdd24b2bb3f13c2fdaea6d9baffdfadd89fefd362878c17598d759a4ea3876844d3b74c81e3265dae1ff38b294ac5f169d646d279b63b210eed6950d31ccc2501d9b6148c5bc601b514d640153046c8c0145217b51da5c8df3d25e92665281e939de15492f616354b86e7534e3dc9761fa19bbc924b327bd5cf2cbe15c420eecd64513a9771647da}
\pessHexLine{233ac5d1ed41fee9d0562a99e8c5ae9360c92562504fba78bdaf380f04d33bed6a732c464891e1440ba9d3824707384d60e3a160a216c9fbed3ba80b00a260b17d67d9150646d4705c8000a725980925f90a44c42fae53dc9991c6b1c2849f88582660ba2d05ed0e12b3ef18523af72c6dc820eef6ecc8dd1bec5c9031cc6e1be8ca40d2b6f7c0ae8462c5c8ca55bfa79928d70900da85a0ca544288b4e14487}
\pessHexLine{0ce87178dc8b0363f477eb5bdac8b0f8b71ebbab61f15ad13a7d407f5d13126deff7903ec76edc353e14c9afdbc310872a87cb3d379a3305682784eab6aa778a6d179e5391057070b63c04070fa79f2e0906b876ceb0c77a5a684933346dbdfdfe5f6e375fb225a7b930d311a725740b586632bffdfedf3d32cf2bf07cb6470436c35e691e0173b389124602369645ac3b5100cd99ac6e2494bdae19edea15c1}
\pessHexLine{0ab9818bcedc42cf090b9c7efc0f063ef403c889819a8b50bc6dc718531db88df0e7850eed72ac23307a40578e88747239ce57c812dbfb5e1e095f94494dcd2ca530273826b130df5487543052bddd2815cf1bc14804b525671128edd3dec80f0bdc14814188d355c323411ebb11e3a0f1bffde712fbb411a141464749ed533abf5b466cc6ad8c581f13c8afaef32219520b847205fd02fe1f0a680a3e4a31e1}
\pessHexLine{389e68676d836f8ff380ffce833d0f66da79d0eb4e0e364b9188767c80d97dbed03e7256f56a256388db9d5a38de43dc8c9e412f174790cca0e4079d29ab9d72d22a80f904661a1d8c18cd49ab5389b1cb21bdee8c5fcec0e3805cb49373d107e812a59b759e71202c8cc4562316c8aa8426b50bed8536173ee2040bae04494b0cceab606b22116bf03b214fe4c8a43f93c13d3b8f21ffb5d0cf3291ff0a7d81}
\pessHexLine{e70dd86235a9be44fed0b91909d2dc1cc5d074d625d9d02857441774022ecc83f61fbde177d200d16828c2c6769450824e9ef665353411e89e37c8d40a6e230b6942ad30dd78d3abe0a0c165a14865a04a1d0b30a455e5129fa181e1bf37c10e6c1c28218a40bc85cb26ee50181b726ea7ed77de2cae909e786b0048c7a56f5ac5524931f2faeaf2570b3ad2d9edebf90003a2605da96150446a2fe9b83c44f2}
\pessHexLine{a12cde300f48d2841c42cb0a2324c8e077bc4754a865384d79b51e6896114c88f37245ed41db359877071032013831ceea04564d7896b58d738595957a114724111be8d16a65fb10d7849bdedbf491438dc43d33fc7d1d75afa3186da88f3e7ee2352d759895ebd911f45e835df65e1338d0b24f5d5acc4134d7a7193ac0bba1b9971c6db6b2eb83c17395cb8ef7baed777b28079d334de6c43f3be04faa7585}
\pessHexLine{a01b23691a872e7c4c19ba5c47faa66cd2b47d16e56551da41ce5bce17339fe54d55480f7be0a83b253da60d6e4696b73527cc770836430bb5e2269d9008a9b201e0b939122a197cec7f3703f1c7e6364f12bc8d1f46bf8ca11ca49e1b7106c6b523ef3d36fded908349cc4905922210ecfc4befda7add2dbd78a3776baff0cdd85710b6d0b5ac2b9e9b68ff3ce35ac3a66e489b7aa85ca4c7bdb78bae69ed94}
\pessHexLine{047358894396a5f07955e66795cc71ed1f4c4ffcdd9f6804c000fd1c92941e7997b13f150c8e61347f79f604ba3827f3438a5f812a78f88ec695ee68cceb07bd9141fa1098d485b9737ae66d388cf4c96f05d4e40af3c0313458128f3be89cc89f74f57b665d7d976ee393ceb84e03e6f39c368de8fb6390edaf9b54e91aa54e3bf338390f26b23ded8914ed580c432e6c0ffb9d455b755a3439c5ec1cd424a0}
\pessHexLine{ba589559b2cf75c0467773ef1f51b71369d4e488cb76562eb896f6cc5354660456506b6134d6b05b971410bcaa38f4c939873c2b79664e84e885f9c4c54af3f2dd55ce80ae0a01f9bb0d1d98b599c15de70d42334423e05090bd68ba61c54f89284f6525bed5831aafed091fed2f9c972fe4baa040e8e48af0b484ac449cddd987d262638e8a60193df66ee68b1bdf1d49b60cec86021adc83e1fba5f1e629df}
\pessHexLine{e8ba12d0952502d57d76089c01bfb700349d8c077a843157fa8b67241e910bf1e700a0b26f6e41bb5267d863426787128590ec82763174e582fcb4d57423a02bb3093bedc629a4f17ddeb823b6de8317f6b1f1aea982edf36e7387d3cc268dc72ad7240edb76dda36b634f87a0c6af07a2def58aea01649a1c83a5f4f6ebbfe222046072de31c021194c158f40bfe9d140d475f5b45adbeadf7b29ffa8d8300c}
\pessHexLine{db10b1afe31f1807b0fc51a130bf13a1be75fd4031ead9d3ef63af03e701086e2cd0ef4f787760d542d2fca6e5f69b3f33193047582e4623677ce8781774f7c2d4f8cdf11cc1b975e57b86bbe98353be11f674117187b698b829d58ad5a0b69b117a9e1bc82258444fa8fbc62a09a42b7e5808f19adef95125cd90feae574a27ee6769ad89eca1365568d7a4da8885fa097dbd549d2e75c32b2097ed9a22ea64}
\pessHexLine{789f6d69f31ee0f69bbf2184c6daccd9a42702bd407c6cdbd8f01c52e8e18da2a362a6ea070a753296eccdf8d584d68130787ed70ec0272e4a7a066a81064bf4136f70443f6947f393a369db36c6192042c63c6b5bc81ef101e3e12e9ec52448c48027793592ce08a0c68344c07fe67c0fb62b3c77a9739c1fe1c3fdb4874ebb248b3a3f1002a3d021c2b0fbaccdbaef67539ce9e136dad1be5cef8eecf0a477}
\pessHexLine{ce67cf070cb900aadec043f48e9beb8d27659f63b9363cdde1c1c9fea1c1fb39384833bf6747af7b00d4be901c41ba99f02d01379f0f39d029422e842f47d3e64d3b40922ab605c502fe5a134f26501af1effedfbffe1f504b0304140000000800000021001a6c9bfa72080000391500001f000000416e616c797369732f515241434d436f6e6372657465536565642e6c65616ea5584d6f1cc711bdefafa8dc}
\pessHexLine{76e2e148726eb43706b9a26003b6b22629e4200883e64ccf6e6be7cbdd3324d78a811c0243c931409053e04b8024bf23ff84bf24afaa7b6677c965a4380224f5ce747555bd7ef5ba7a4cd536b6a3935a951b675cf2edf9c9fc9b97aa33d7fa5cd56b37318726cc9b3ab3bad397eaaad4bf6dec7a98f6a5715d634da6cae4abbad34b6d9febdae917cad861cae2ece22279d9571ad32e54d596da9e6bd7f436d3}
\pessHexLine{6e327972f40bf2eea9e3c5a933d95a778e8ac652b7d29405d7248150670d7cd1c29a4a93a9738355e20926e5a6330d82a616af94dd50a9ae74e96252752e0b61b26e35fea93b6a559e6b3c5676a93b5256c34ab7f83f9ff0f44a2bd7e307dd986e25c6fa56651d15a6369d3eb2008a3263b3de74091d3d99d4aad2ae5599f6c9ee4176a1b1e8a481670a0831380bdb2cadaa48d03a35b51f9c944b80d9adaaaf}
\pessHexLine{d5cdbd2797aad504dc4cde03ddca941bbfe6c3edf1d87ca9dc8a1630b2a7c676ab5c6d26931ad39aaaed3dd04e678cd86472ad80293f7977e3a871744c5f6357e9ee0f7ff981a673fc5c28848ae5ad2399114d26b92e0099cf0113c2683a4f2e74d7997ae9e8df7fa517c86b9e64aa8d687a9f1d892b1becf29c9e46743c9b103d98a06cc5af695af435ad68f66b4a9023ad9267c1bfc573c40aa81ef77b3ca3}
\pessHexLine{fb0c4fd86e3a043fc76260ccb502c3b0d18dd595ecfaabda8081d808902835cb1a2fe8dd099dc2e3e5a6d53fd06b78e930a29337dbf129c62f9b5a576db7c10fa4457015a23c010c05c62774f7e39f01efdf109e9fc19bf54d5381992eb9ef9ca697c7b3d388da28d1b72df6cc0372cb8014740b3466edf0a6e07caf3658d4a1f8a8a9cb0dbd86ebf03efe6f7ee29043e2fa2a053a79cabfe2dc5ca7555fa6fa}
\pessHexLine{3bf90f3f638919b39dee64328acf75717890299ba77d8d69b5dbda31122b851a6f855fd3a7c79cfee7834b36626839785f6a69850032051aeece49618e9554db22b1fd0896966c51e225a6db86524a312e8c2ef394b160a139a24b54f258dbbb55cc5cce7b488914bb03db454674ec5504420128584926fbca51625b7b87df889b2daf42adf17a4d110b939a1e0a0359ab3446221703cf4044e0033c9891739a}
\pessHexLine{d10779b05b5152c5a8a068dc748f0b6262d49b22f5bb3e625260646fe835bcc5878a025671288bf8503586f5deecd3cbe45a95e058dc02d530e5a1f94ace890de6b1b957d3c7ca8cf74eb6ebb9b1cc6a5664ad2c9ca9aee3d27294a99a72e38437f7b5dd6fcd1ed02e888347bb52ad8886a01eb178e549e1bad900e8ff8ae703e94ee06140c2e3fa9149df17a2b6694ad0f77b48cf02817bc607615eb1acdcbd}
\pessHexLine{ff3db577efdf2fe2f6ee8f7f1f348f16522dc3934f9e79859dee9668a953416fea56cd0d2deefef463788bb2586a5654b18ca8b04d2515cfaad37a210e532b5da5323da95a4b53d02929bbd4f559c668e140e1206112e14fd261a66cc05e18de5b7a4084c3319e5e353df65f44749e2c38bb36b956e590dcb8592590b132e99c9fcd4be59cf425d9aa4193803d2bb4fd0a4aa5ea4cefc9d18cb395723fc73658}
\pessHexLine{0c71b2da6e13255e6efcc6f9f4b4a820b2c3abd49ae5aa8309c6213f5ea96f61ed83c4bfc36258971fecacfe30659cc8e86376920ef970d2f6d1a403323f3be90567f0f14997baf87f72e683fbc6e468ab7c089e650993fc21208541adbf5b33d185f3706aa4553ca6a79fafa1818213e4f798d65bb60fc7eab7bdaabbbeba9056731eda35568adb535e972d7c24735f1f8ff4a85b13a6f49aa6c128a2211c7f}
\pessHexLine{8887580650866a4062a9d365019203c903bb7e0d99686cea57458b313418ef1ca113ddcd5dd2aea21d7778f2812cab6d96c1b0d6b71d9fc17c96386945785445321c3ab913cac37455964168fc21f8e0e490d55fb0af2d32de091b44e36e7c949d07832a21a9235e667bbe21ab5e7a56bc611dc5a3dfd1f71a520c4df284e5685379ce32847966b57d79f7d33f05b598a5ccf273bc956e8a23e5df1236239370}
\pessHexLine{5383392185bd49e223bafbe95ffe943abbd6b86d4837b1db0a8cf71695ab76e77e33349ec26d4c9c5c99eea8d4f51208348598eef7181942de3fce04ae541638fe485cb7edee88665f174d998ff11cecbf4520f898d3b8fa680650bccef7451c7b2527c03ca943efbb08e4d91e60738f613840f6c57dce0bb7f10a904651fc45cad00e87acd9aadc8c652e696c0e4973cd6f0aa62d7a3e99e28feabd529a43a5}
\pessHexLine{a643b88f6b1d2a69e375110eeec7d57e4668c7962a8ac68098053f0391f3c710b11e91fbda2f98d8c398bc1df579eb5eb46fd1b851b2c1a1704025491423476f7bfd195fa1af71891e093c67821196ebe5f6ccf760c555f624b4cadc8f92bee6ae3446f3746baa1e1c6cecfac8ea25fa3a6d27dff56071b86b8f0db6d40b3f97bbbc9632d91603ab64664dbb4fed5681d95983be7fba3a44ee05deefb2795017}
\pessHexLine{a6c8ab83b7bdde29ee67760a60355ae49e54fe4bc127bf92e7af926790ccfc970f1612044efdc13c16d6ddfb7f8815db7d2a962fe41bc1095634aa0e9dded9adce7a8634011c079610e34fc5edf644f2552acc4473cb07263d7e899e6db308d7a850de874d02ad4327af422b2f6ede40c5d02b3f0452b646c8e9f6e09ceec891a01b4815e4cf190047ca5ab571f2a585152e900db56c6a551e75cd919427954d}
\pessHexLine{b3ee5be1cb5503811755e5eb9fdbd3d6e103069e2c75ad41d7c6eed168105fee2fd72c84f73e6c20eadc9fac18ad78c8ddf28d4bbc10875a6db8f3e02f3a0bbecd25cf8d1c3ea8d1e44a95dc51e5971aeb61f17cc675be4bc6b3918c0312cf2d6e06e3a9e023ca09ce9bf56825adeb180677718dc3f6ef537c5c701b0fb0d2f6028d9fde5a07b3291fddc6df1ee82cf1578378fc20231f8bc206fb4f60741e25}
\pessHexLine{cf5e1b6eddde7c41b3406f07c2d0747a765881239e1d6dcb419cbe1d9d9e7fd8e92b76faf631a7e7079cbe1d9c0ea5324ae2432f56ab9cd2f8b1172285b83ef2dfc73ee1fd07504b0304140000000800000021004ab0be4dac090000e71a000025000000416e616c797369732f515241434d436f6e637265746553686f727450686173652e6c65616ead194d73dbc6f58e5ff17a4980984244dab9286266f461}
\pessHexLine{3799aa8e23b9d54c3d0a66092c89b54000de0544d2494fed64a6d7763a3de6d243fb0b7a6fff897e49df7bbbf812292975635922b0fbbebf77a99665a12b38ca45b631ca84df9c1f9dfcfaa4c8632d2b792e4522f565a1134f3d047721650bf1eaf9c545f85acc3249781752e838f5bc4ff77e01af5309264598bd448b15fc52173752c352e86b5006103d934b99573281d9062a04ce5425b5c860aed632d9ab}
\pessHexLine{88a6b742a2a059ae90298a24d1d2983d2df28584389531932b05ca52cc994eac745cab0a449e80449e1b8f0957aac89194a90afcc38048fc1a5716cae0be0961ef532f174b694a114babd8506d52e6552a8cf4bca294390c76d906c3a55762931522817b8c0ce7d2a8a4962fc452651b4bb2b5e42b5d2cb458760bdfd422afea255ca8452e931e8845b4967fbe9671cd8adaf773a9f244aee154e6461eabdc3e}
\pessHexLine{1c658b42ab2a5d9ea15f1cdd23f4879aab98cde4794656515132a5a5587f89c4aa99149581c967fbf4ef0ec0b98c4f6559a5f014b73d2f475d8b6559b30fc1c8d812bd115af1ca772b038581033843d3c3ed1ffffa7bf04ff0f595407d243903182200ff3d2e9f8417b2aa54be3081e789d94ccb1b58c1c1941c985caa04f99ec07b08b5b5a7e7a173d1c94b5895cc65ff70c5008831db7800a9b8c168131a03}
\pessHexLine{08977ca212adb6c8c03ef82f4515be97ba8850e82808c23162cbb5882be876d00e73fc6b097a9eca4d25720ca00378297f8710c880e806c4ebf6c77ff82c142d84b9fcf8f6c77f0e308a5c2ecb6a03fe918d733869f0f0fffec8520c894284a884ed25720e0b51915521471ad69cb3a2c6f0e737b422650dcc33b1c0951718067940d6762146687efee4197142fd42cc8612fc507088c84ac5f812172824f8c7}
\pessHexLine{aafaad8cc3628eea231e330982000ebfbf0f312325fc224b3873618cc2cc51b114391e4c510cfffa608a8b686bac02898c55228387295a51f61f843132c3a0dbc1ea6900e3012b2b1b9be66980e46037d264b77c09fa0b22eb834c98ea05d1f9aef5823576635bb0849ff64975b14a2e8c8abac2ac197a325dd9100e1e77aa95ff4664b534cd22dcfef067b07e03a2a15afc941e1d30d19adef1ae6aeca12aa2}
\pessHexLine{a60e27df12015b1e0facf3edda8105f4390cad90ad7041289147c3a73152102e64756666a7b03f656444b72641090f6d5cc1471fb5cacc8738419bcb061b091479b68137c47dd43018b9e866eea3af4bfb4965f3a80d9406a4d965414c5ec411c5442f00f683d1aee5f1eee549d0a3b4154c0dad1d5970cfc6c3f49e0623e41f512d1a5151d232a96379f67a74fbc35fecf3e9576897548d9c7bebacb2f4dc7b}
\pessHexLine{55205ac44e6702cb2289e43b57d4c8f7dbab1c02a359516452e464d32833334857574877b689626c9106528e191b0d879f7f613df526bdea42bec420914944a112d920b37a72eb3a55381d18ea2fbd5a78fba7bf63c00d8a79262bb8e46640cb6e61d67487e33ac1a019b607d700666ac18965915d516e36b9a81cc0e5def8c9787a699941b1940bd142a8f79c05213da05c08eac0ea7c4e11718912750d6af6}
\pessHexLine{f9103de5bee6a6990b4b62f2ad8f54bad86e3a95dc013b1b329bf5b4ed3835cdcacf6458e1c4646c47c3964542475825e7300bb04607fdedb25861bf8be843ab455af5eb15ab4d75211659cc1c22406960f209169b6a53ca301638d9dc695f773c1a71509870829c07347a06e098ab3312c47ecc2b5784298e844bf93e530ca1fc0a6a837302a481a33bc5dfce9c3db1e95fc7700af6e98965ee93eea68ee38f}
\pessHexLine{210c83d06c96cb162962600e09ec440b7da4175822eb1c244cbfc01db211068fed0915cd04d5b96c4af4c435f3fd516b52eae1044aeedd061c0f0119322e128a083b08fe4a6e7ab36078427bcdc031b10d9d12e294e8dd3387864c7030fa74723bb11c99774486abfc201ec14799d109a63a7b0ea74c0f5ddbe006b844f51b69a046a72136b927cf460e4c9438bd26f0ae2ddcad9aa6a835361adfcad276ad35}
\pessHexLine{a9cef1742cf064d20f351a6a5ed004d9b3c098658367f09fbfc16f7255b921873da6c8636a0e6adae98bb5298741236c6859189b559991bb81d6e138a45602fefec85f8793914fd34257f2ac5291cadfde550c45af731e94c3aff2b7343263eafbce08e41c0bde55070c7d1c2ed7b08194b2080d891981719084724d62fefb5fb67ce8f576acea9f6429b48e0ec79d1b53d91525a2faa009a63b3737769324d2}
\pessHexLine{6ba666e5a6f8b16237f591a5265aca9c55b63cd114ee6f350da2dbc3db10dee67fc1eb17949fd213d3f58eb54d537a5a43f7495965d123b61e7fb03326f8336647d814e1315726cda0d92472403946a8bcda1e3f28ee7b309835340b70396afa1f665f6069a3e1ae916e9b5d58a2ff60e9dd57e9ed8cabf213d26e0846b57958325c556556259da9b7f3e1a2a242e3df9bec34d83e06c34a77876a621466c502}
\pessHexLine{cfb9d96bb15848bbd4b71c3ff9ad65d9743bd2b037c51085282eb4e623472ccae7efb861e3d3f4d927c759115f73915cd179b655924d7967bb19e01f57be99b9ade93ab938b96ea6bcfc225365335bd3b5cb25cebde0b35f4f021b7a82c2caa7fb15771781a4ac02fefb5153704480b97481330572bd69cb8f1b3c9813beea15bc79d4cead9522fef17bd59054889c541107fb3c0b689ee45c013a78e3169608}
\pessHexLine{58bb5ed41c73a63bdcc36658dbf3facfd4fe6c7511c323136e4d1f2a825ce7e6598b7ed3a1b73ca60f749b1d349a33600780b3d352ac6dc021be094dbd7c52f0477f96240fb16faf7a93a1a3c2b5b21b1269e8126b3b74e100341c791fb831e9096d8f70b660791f5ad3198b4a999b3a9af3717787f28173086684dbee1d4e3baff9fddda8d472aed677dcde4ccca908482f32cdf0347a27192801a51e11d551}
\pessHexLine{535c0667d4c84e421cf2295f6efaee40fd012aba43f72e255d45d87110a7f3767306c7d1054faac13472a98d86bfea92bea926438db786f1fe6910b92b0a5b67e2c38152bd69257d2c53db1af270c6d2a8d90c63cc9be64aabfadd286d3c8bc99dde7493047b8c44f677c64a63e8ad7b0c78b4a0ee10ad29b1b661b10c08e1d2b11d17bee60bd706d477ca47a69471cba729813bb974030fbce1c591d572445d}
\pessHexLine{61d4f4ee2beb8f1ed8155de9efc171a173cac718d91b98eb62c9f7e865ba3154e9dd75ffbb5aea8deb4c74079f0b9e65eb5ccd0bbdec5dc6572abe464185964cc6d00814531a24189e2b9ca7baef06e642efcdb06396ba28e67c53df4ed4dc21cfc40a87b19fa5fb52157533c81b77838b4b57aee1a210095d9bfb1ca32f59b573349e09496404743dec2df5b03bdf8b84adac4d5bded5be83ffaf470f480f92}
\pessHexLine{c52235186f2daf26dcb6be18e884fd203180cde89a0f55902d7bb978b86aafd4efb55684e9a80556c430f43cac91f4fbf0f733ff05504b0304140000000800000021005b96ec7bbe070000f513000026000000416e616c797369732f515241434d436f6e6372657465537572706c7573447261772e6c65616ead584b8fdbd615deeb579ceec80187b6853ed04994609249902049ad6484761128c4a578295e84}
\pessHexLine{2f5f92d268da02451b04c9ae0bb75d15e922405ba0fb769deefd23f44bfa9d7b2f254aa319db40619be2e3bc1fdf39d7aaa82bddd26529f24da39af0d3cf2edffde4ddaa5c68d9ca69956fcaaa5022bfd2623d520fd20aa59bd1e8d1f98f6896495ab8d75448d1745a2664a82981205cd44a96146f4850ada1a0c1f7bc5a4b4d71d5950955e5a88510b1683b9113f8ebbc6b4223b8c960c3b996b9685555522b}
\pessHexLine{9b960458e2aacd401937f25927cb965a11e772146b512e32d990d0926a01ebab9458742ed6219d3f1a95a2904d2d1692a6ef5d5f1fba746df51adf47550d8baf64d9c87794bbb9cc9795566d567c0c9f0e3867ac9c1e8aa511c72aa7baaad2f04a2dd81da1373455abaabd5c2c64d3d067b2514927df1785ca37a3510959555177c6376aa4e1198d56422bf3c65b37543574411f2b4465fbd59f7c4ec8393947}
\pessHexLine{7adf61f4522189142ba351951049883be2afda06cfad5ce2fe4bb931314a64dae700b221962e2623a26955772e0b56ef3979ef2bc4a50dbb52ad425588256c8214fbddf7c385d0c9c8cae3343eed5ad6ecddf6265fab65e9e3e1696dc47a1f1acbacf4fffe85068fbeb52197c87e8c7bca55dabe2774be615aafc6e53628e5926e7d907912814ba49324e2f0891fc2f984d2ae440d4edeba4b31f6c342d48620}
\pessHexLine{3604228811ce1aa52b50d68863a56531f4236aaa42e2c205fcebc446eab7779cf332d5e24d2c7254a64c665cbf509a4c981bd6d205ec25da7ef307bad9040771b2b6dd5aca9b0d68fe6e68090fe193edb77fc3cf98dfd22ee6e6cbe4e071ccd18a37e0ace256a096b7dffd23cb834c235c4126b7dffdd3100cec733ec1f0578ff85eb60832e184da1847f206e16806c9a02c270f68d00061e87311073bd1f343}
\pessHexLine{597190c50fcb1a53a61f9295891530490c2458e706c60810ed28e3fb29c7288c2c06a596a92a25db678a24d8691f242fd87efd474ee61a9c93fb234729e090748a7c206ef13ca0b7a3e0ed083e43cf0fffe6d6d41501e244aeda8dc9fe221325fa4c4c6212ede127e342038443c1155233151c9cec6e5d29905ed3e785088a38e8d9e77b7ee0c485e1c39f5c96cb369bac1b77c7fc593ea0d596767c1fadded3}
\pessHexLine{96b5938bc2ed6de16ecbb8db104e0f2364a92ff59200914998a24f32dfb0cb1b0c06eb509420fdaac423cc847608657f6db0d82d947e249f05ee0749809f7c8d03cbbf6f0d5788a7de7351cd87c1dec3f5af2a9d3461dae5f92f45def5f861738a66e7c60fb5ac73b560d4a876c14845de489f26ae815f2ad095c7cb041a715d99567972bf4c43c4c131f5e8eda7d08716f8c346e6982d32b9ee0ad6efbcb9d8}
\pessHexLine{7ef5bd3f7939b53315756512151555122d04a74fceed3cbac23ce4945974a3dd304fb142b4213d05b8ea35960208908bcea2ed7ea3e015623797cc3ee139b46574e5db64fbedf7bbbac3cb19bd78de53008c99e31526cc60c4982de308150d6ae3bb4a51b21796644218d1c6dcf270faf3cc0f75d74f4a8029fed28cbc6a25752645d24fb517cf2152229554636b32a6b2643badbc3bd3c0c748ea471187c261}
\pessHexLine{d4eb04c4c324b9a007e260cac553e50ac8c0c27ef897f75af3c6ef679a67923588009be1876ba99619b60037d6d014f47837a35038d8deb2531393d6d8bd40f21b1bf4c95bbbba663d41a25a8c8767512e5394de7c801c27337380ee0fe58727af0b86516ee776af7e3fab2a807ec61743eaa6d63deb829bec940de091411bec26cc3b6c64377bedc82d86ce9fff43e6c93fedbdb6b175209fcddfb0a3e94438}
\pessHexLine{a188e3e8db48d90196590f5c296246cdfb85d2eea77667e4eeec77c67e4f746b3d609973c30b3a53951dd015c8959b621dc55db2c4b668f67ad12fd3f01c3107282c244e098de14bd50d4e08351f314ce71f96bc33e6358ade9663669e1fbf8922043386f8c2ac662f9e83b1f763d802d90c5f6767efe4d5e2cb6b75cbd80ccae335b8276ee026e7f0c78f7ffed3b3e33afa627c76cc0751b33336c535cb4f80}
\pessHexLine{b77ff51f793f1b9f1d17214869eff5a9a6daf50fa3d7949f0e65f4fbcdb436e785c76f4edd2a90d8c44f839e1e15031ad5aa95dd2a5ea921efeb096cb4990ca2d76986ff6f455725962e94b5857f83aa46f57ca70bf671b9f755653f94952e2214af7910750d215ea256c09648a5e9f6f7bf33f6240315d3396f631cde61fc70041aef5b3c43d0c97b62f2cc85e4527034355986e1b92b3e9b9a0f391fe34e61}
\pessHexLine{e13ef057411ee8409655b7cc0295074a078dac03de955c32ee1ee6434b3e3cc1ed6d7ff1fcaa6f95f1d9d5aedcf6f171fd14b6388137ee0b3b209c07aec1029c18db4d2dcdd130c21e3da7ae51e592acf241b0ae3e82c2a3de3b541c6f222c0950885248dc3bc3fb41b2b7752881b9e188b591bc5f88362cba9cb36a7f303822f2f058a55159b511363f48f6fda1ec6c216a030b4efe9d5331740009168e8720}
\pessHexLine{91db7776e61dda625af6b4051f2403e6098dcfbcd95d56ee07c4ed484d74bfd46c36742345cd55dac115380d6a4dbf181f04b8cfa0cdd029b1cc66038932e42f3536cc311088abf8306eb9e05388c3c713607832943b43bce36c5958889c23becba945e1dd137235b4e1931dfa9d481a02ea16e9fdd7232c343d56c8a578d5cdc3814a14dfdd3572d2a4725238bdf2a4573ce8d1b8e852dc2bd3a9a4d0abbe01}
\pessHexLine{78e2d9c52dc17d88b964fd1c8d6499f0bf97fc67d6ff00504b03041400000008000000210019e988ebf90a00004221000020000000416e616c797369732f515241434d436f6e63726574655461626c652e6c65616ebd19c992dbc6f5ceafe89c0c4410a461e522c9b46b44492557649bd1e8a662500da0494002d05403dc14e794544ab9e592e494720eae8af305c939f993f992bca5b111e0689c4d2a0e815e}
\pessHexLine{debe33cd37da54e2795a56daa491ccfcb92e22a32af54415a59aa4bc7f59c8ec58a6a5ffb39797f32f9f18b97f921a1555f57ee7fe42c6b18ae9f6d322d2715aac27937b777f242ee3d8a8b214b18255654ab1d246548912d55e0b822b62005c0a5dd0b23a0050b82d229d6ff0a68a27950c33e58bc7ba4a0410b93585488b388d14dc5a09a0609d02a5b0af33250b91cbf26de98b57000d00a4f156d5d82746}
\pessHexLine{bd01fa4bb1017211492643959580585640407614726d9412b98eb799267a36069ea3ca1777ef4d0a99ab72232325164fafae582ab5e05e218d9389dea84290181ea7f6e1325b03895592bf90fb93952b996f32a46391ee7475194528a9b93628e45417bcc0301772a3cce3d454492c8f6261d25c3d9765225e3287cf649e02f948d7c268bdf2bf282ab5068ef972b3fc2425c8d21c2793024807216f49bca264}
\pessHexLine{9c93c94e9a94561cd44a291e8a17a01271fdebdfbb93890c43a376e271a6a3b757e97b251ecec4f4e7fbd2cf54b1ae927a7fa137db4c223c3ee03427eee8fac9ad0f7f51000d78ee1988cce95c25fc8034562b50381cfa12342b9c0390c477f800bcd2c6c3d944888e21fa311806287b14b938f83b9931ec1294509d85bb90a961d88ed352c1b239b87e25df2ad160f0c68ec4466fda23c0101896362a67c401}
\pessHexLine{2f8fe1079c8095c96ba05d5838b306a2b8fef097c1b1697dace119451c1e016609fe2b5ed379af2177d992952bb356c179a9d0fe29c2d98071161a1a0f0929901bb0c5382069f83e8b5e61b00058c78eb011c5d71bb200a78f19e1a52b019c08878938ba0369b44a46072e4886a5ce95b8fef6fbae7530e21a8c4792c17f51220b580ac4a7670d970f9abd787dfd9bdf89646917d441469538c511649508aebf}
\pessHexLine{fd2b1c8258a304b89d6a65cd02b841d856422cd313998b19737668549bc89d1210b61a019ddcb8515c04c45a47c706ba36c25c334d5e9c562a50efc080571520c5dd48176b232ee009b40d01095cda57876ad288f59c064ee904d6d8431963871c447346d2d6e103f87ff0d3f2453594b3de16f1a9b90dc5ee24a7923fce58d2b5575abb19b57a56c5b658e92caea1408249d0f5884bfbf28fbf8902842392a3}
\pessHexLine{987d4650597d3b844192bc346b1221084238ec133ed2e1a7c51b610dd1e2690899f46c73e7d1d7d11b06c600095b321d80ad32324e6d0e38911a25e57220b644c2fb712420e15e487bc328540bf0fac3afc4c11b17f2b80c9bc845b2f712e925e192c3c85b75fc4a8efb0fe42d0457c8eaa7ea38ee460d8c3300be43001685bdd38a08d6c107ce46efb70dd20398f406f33cd20171e5ce1db2b461be68b8b72e}
\pessHexLine{e3dc44fb43200f9d2598b44a4f0b3c4f8a67bf698908ecfd3ae9b459c5ebb9588fbd909d6644367da188ebdf7e8779aedce61855e08b43361cf1c1fa0067005f4081caa0d850f1d536873574577774b1538bfc8250fc523873c0ba90062ab10aabc9ba44b0a5445d6dda62628e6871014b15d632153b54d4403536f7af5485d526ddd8605145751cef2de0f3123eb48e2f5c2ddac4254d866a04482d9433994b}
\pessHexLine{fcf38f6298c89cb94f40a8bed8bb7e0835ad586d0b21c33a1c383def90a17fd13d06a78627a6ae9fcb8d70f0444827a417ba9d9a837006e46703ea29ecf5c80295fe993216b2e630d373a4362daf10446daa3aac24081c52ac0cc13343c877b8674356a1028411a4ab958d259ff8e0c849ff22dcb3d7fa61a7e5be91998de37b0898a17b767dea5ff4300065e1cd18a667214d6fc032b598383ad111944113a1}
\pessHexLine{4e454fde3490fde1d8f7af81d57052aa55d0e4fe631d6a0e108a415df035a58ab0137a6067d67b9d9ed59c97604eeaeb0f6d0e133d2244258e2bcf4bc0d56e73b3e08aa0af184f868763ff3218f2e02ea240516f43e8490e270c649e345e9879a1f10a4810ca821b515b5d2ae5b2630d76bf353709879a93e1f9935370b504611ab54a0baa34d1ff12f43f0eab3175b550b340220f3348fb50f7481f526e0111}
\pessHexLine{1d8a2e1beae52ca4e2e011c5f264f9c8563a79e897c73c775def735b4ae23ea71ecf7e51b897fc157aa7819ff9c9c6d681faac2daa121b288d92f1535a199aea8ed3223c61055007ddf9cd857ba6aa2f581bd45e6fcbaf206c91dfc08ed8e8923723ad0df4e6b25225f12c50030e5283feb74a4d59518cc6bbae65026fd54d732976080caa920b2a9bf8798acf3678f662a64dfe14da8513c9cdd377c42d3ccd}
\pessHexLine{7ef2e3b6cfdd23df434100022a316a1fa416f6f41eb18f655c24c168198763070b2f087127c9d003a69d2db44b18811109657917272a7769ae010e64a4586fa5894151b9de414a9359069f54963c16c1e1452421ece27c86f9a32146ad5b3b38f828cfef7b3c63501ae3914bd15b9b8388b5d53b243bb4d8b9cf231af11ee36c5f566c06ef21b5912da4b5b6e6569474a5572341589ec179eaffc449861c6bc2}
\pessHexLine{ec982820b8018bf566b930bbb794cda95cf8f2b0e96011c4b0de5550c32644877e0f822ccec684d12fcbdcf3b1fe7601dbd2554742281dd95579dd0643441c50c40c3ba5eb7f4d596edd1a005f750ea87b29fbcebd54af9582c2fc5cd00650f69e3d5b4aac676067d6abb01be1e13f6e6a17e0bab6abc57fd03e61e6973c41b4dd0977ceedf0037be44f5074fec5526c4b9e70da0ecf698e75a64440fb2de1e3}
\pessHexLine{40e516f04fa65035fc2e681481c7c6530349c8fb6ae9423e3bd329d62e64149a58f9d1b0726ed8f5e001c4ba3fb9f72eeedfa776c2b105fb1ceb5af01e2a6cf75cfa0eaad1eb0fdf5b99617729bd513f72f65edf24f7038771bbaed69dac58d31f6ba19a918783d968a78c1c4e35583ff417ea74cafecd35e42ec8758181111a38a381aeb5461b3311c5747811fb141026e29b4ebdccfd3be7eeaf8d9f169995}
\pessHexLine{0cd7f85829d2a0000ed9ea844e1906519713357f281852db5808763e2eb79995bfc04c96c9827b263cbada66d9d92ed6ed79990d1ea324fcbb69b4a1ebe3ddb45bf7d3dd410af7d4f5a4cfacb24987d2267bed51fb3f84efc6d24e2d05ab40d99def744cb999f0587581212c1b5fa6b21094e275278bdd26042da575d3ffb11f36bf1cb14f4072739adad3e5b28e8b4cbcde75375b1bd4ced6f1329e911d6ef0}
\pessHexLine{433a0138b9a9d7a10cd30cebef08d82632fa453156c0a041f880ab1c6005fee04a996853bd821c81bb705f1611aa7a31b1e6cda6e6d095eb3ffcbdbee1f696a244eb522db87f6b97f36d56b996cd246d6aec6758deba9c5da9d47d8eac8bb65fa1456cc51f741474c11aa23dfa65a89d5f9ccc2eacf21063eb70362ca0926c43d2c4221aa506e2f3806b963a2e257c8fe352c25109c20974bd470f03ca37d674}
\pessHexLine{0781293912ff9d4966606703e2e88e5c319d066c05298626ff672d11d9a2ae60f61f0803dc8a1178bd7990f74603f781c5780be0355d4e409a7de93614bacbae5f0304a6031fb02231298ec1266db9d1e6f1db71a50e1b6885589c4003e66d0e7fe131a855f69049119f3efacc468dc44302f86e00284b1ab4db94061d6aa14d1e1438d21b06073046b2c336a7d5619394b6c46846a43710e9edff9701a9c566}
\pessHexLine{d691f7cecfadbe1de40d5bcb5a34013656afdb99633b1e5bba36b1a217979926c7e4b9a3fd61d97604bdfed46d575fa1e1398ef42f3c091581073cddf760197a56e0cbed7a679bb47b2d32a1ed6471a42418efb29bf23fa14e9b135a13084f530d45e5c6239ebedba63bcac001e98aff2ebb39d0e90af587b4eb4e67300579cfb6edf28696ddd6660d751076f7dd69d7ac9f73218dac8cce816fe2a0c9966c31}
\pessHexLine{bd1fe09ae9be2a62fc9cfda1ff5f504b0304140000000800000021004a511670bd0d0000362c000024000000416e616c797369732f515241434d436f6e63726574655461626c65576f726b2e6c65616ecd5a498f1bc715bef357546edd24450da919599e781048b4040bf1a2501a0488306e14d945b231bdb9bb398b84dc0223b92501829c025f72487e41eec93fd12fc9f75e2dbd909c19497610cb12d95daf}
\pessHexLine{5ebd7d2b46499e1595789ccaf8ba8ccad1af668fa75f4db37451a84a7d5ec8cb5ea421be88ca2a2ba2858c47cfd34aad5431dba43355669b62a1caa7e9265185acd4ddc05f15918c2de8eeb367328c36e57e742f8a2801507a5ef67af7effd4c4c6359960420f242e512b444592ab2a5a8d64a2c0c52c14788305ad0aa2cae47e2152f6f80b4287b8b2c51625964894112a52b31cfaab52837cb657425e4a6ca}
\pessHexLine{1259c9a1508661825017aab816c02fa35485228f2eb2aab7207a8642a6a1986fa2382440222507dd3898174a05c2427a2ab24b11a5a04b952371ef7e2f95892a73b950e2c5d3972fdb927925e7b1fa75569cf77a59ae52b1a532b10dae211d90e31faf8a42f1d3e3050e2f1b2f48b8e20531a397340ea2e7459165cb51030b141b851bf54c26514c38214ef0fb345d64ccb77df179b48aaad23d3ed6d2849a76}
\pessHexLine{98883ead5ce023144fa2d53739893b83927a29d8c8927c53116724442283ace01e6b3351b2dc14d81542bca12ac4322b123cb25ed91ad6b25891a258c7f802e99778cac20d0e26905e09f98b6c53e11028314a17f1c66970214180b134da52dd8be55cc540ab16e7acbd502d610e327c610f780bfc59298ec597b063f1ee777ff9adf0a6787c013b4d14999e6008bf27f09fb790f9d3efb03c1de1dbc961ff49}
\pessHexLine{9c2dce5f466f14a07ce1bde1a597aa222196e23f7f15cfa254781d38834b02f8711816ac5b1f0fdfe4ec19def314cc9963c5f18908336c885525e45cbcfbfe8fbb7432d2121553f16634161e4e05816088e91d95d7498285892f2430454ba1c532d5cb7a4b2aab5faa6b7d2a0ef24f004f424de1508cdaae0815974a40d0aad7c37a56a8a425d2407df77f25d596ba1dcb428a135e320ed25a81cce7d7405722}
\pessHexLine{c6892c85e3bc6e621936f60df72b038238ebb1c535e3de9d45d3e59b78013888d3d6f09cc89c8e12187abc29bf56a4c6d68a4af2eabaf95ee4b48047fcb94094d72f0bfd72d2780549d04b0e97537cbf2c47b14a5788b6d3116438ba049cc7aee9853a70bc3e23aa73df87d10c3a6b9a61b3a695f4eef77f12d150783656ab690661787ce09328e53d390400422722f2218b7976f5b252f98e13895a9f6cbb83}
\pessHexLine{dbc49019e237000be125b23c2f1f571a37b158e3a7fd5a5508f5ea4a8508e261f9a3ebaaad114328a54f7ba013b466a5cd82d1518b91a632f596bd3af35bfc8e7bbd1e12de05642fac173b6d0497c861818c71d665937da0d0923bd64fafbf56bf5145068ab411925272ff8c69795b692888ac92b9c203392dd07cff67fe964346ef650c8ce5aeb6f0ee0f7f3712a9fa9e373eea3b710cc6077e1f608389effc}
\pessHexLine{7c2d2f9430d2a2784b5803fdec90b7c30149c4200cd2281e7e2dab51b289833710c790fe0964189e095909a74fa4a505d3141075acfd20b26201fbb75249ffc93cc7f1d852aa6a546e125019e0c3ac4669056d442268417b6dbdde2059965e55c8b43408908fd39512de78d29f47d5975a425da90f1ef4bbafb6b800c796a8e252bcd6cba3f1d07c999cd945784f902ecd93ba920b9260502c6323ba13fc6581}
\pessHexLine{b036b66db884985590c36bdfae45e84cb0603e8e450842d6e49d079fa17854c54b02170c49ae4a6a0ca30bdeefd1c3629d65a522295797195e5f12acdf5a235846efefa006b9c9ed7c7b85cd96a0f515be5e819ac9b74ccfd5886089bac1d8695ceb8fce6244b11a2579d1d3220446687eb138b3f69b73a4f20e8ec9353f035a2327bc8faae822aa0823aae895dca6934a5f551af3588b9975706f3d6359cdf0}
\pessHexLine{7593a3cec3d3cc11addd77abea1f99b0256614f1c9d6bdc383be07c6fcc1f853bf3f6bfbdd1ac914682707fd19b3d99f7c3bb3c298987d7d6fd29ff95a475a4be46cd00a3eb432ea677c2c2b5889d7123e534fc1c356da4c6f395aa828a6f2713df32d4168166210f410871a4a40018879c854e0fb6e3adcb9f41ade4fafe9a38856ebeaa673c5d81d8da20a278f71180b693db30b253d6e4b1a516093077354}
\pessHexLine{eda120d81438d11bc14975982a8724dd217134046e94231758e6e2dcebe636c826acf51e1a677111092fb373bc9ccb58a60b15be522567a0f0844a41d8be9ccf0b7521a8d049985cd7dae9934201a4d9b9ee069e50ebc656276451c8eb926a7731478b20516ac26a2bd7fca1198bd0c7e9eeab65b081de6accb6e9e20daab5955255c30ed1ceb0f45a4bda78b308ddfb537adf0e127731f8c10deba7c6216cb2}
\pessHexLine{6eb985371b9cd6c13e74c9c6f8bb3536ca2b3d1b1adba6460543edc781b5c5ad38b52fb48d46b688dec25387d5260a0a95948054bc2430ec66e59ea611357642ae5605c24d459d20ec5410ba21f57ca62fe7bc43ddb67ed4e610a24d4eb92324650bd0561b529e6531ece03932cd2253e8fb17914af140b2cdb3f83acd92080512126a4c466d32f8b0774e8d4d145236a7e396d1956e2db5b17221d7b12e57af}
\pessHexLine{1be3a2f2ce33a6dd3267bf59f339db9972f9bc03fc36638ce9f5a4bf1e645b4ba5d98174cf41e9830d98d696b476887326fd72001b9cf883a3bef760803a51473c6d968f7843b37d4183a943fae411763f021cbec4c68c1f99cf9882fcc05af974c4ed66d9a70a876a82c112d63e7ed8a7a2d4ef9f0e6a80f5a01c1cd54e709b28770a72af18f70871b708f70bf03dc5f7317d17d525badba2d5606fc36797da}
\pessHexLine{fd85ceae392770c60b4db08fbd00bca6262f32a4c5eada1fc1b5eb2d89a4ea24a704acb3f57454ae69d8d7dde7b6147a4bc15b4e6d82f4ba592f81739d8a02ed07735e1f3fd665e7de34d90840ebd0f7eb7349da74705d3e4d1a05b306da00e054572db4b62372d5c03a971aa86e729f0057af5158b72a0c6f7d7c426ac71792866508b9ac55aefd9c0b575907f4459624676253ea89264ea7f6ac2ec275c566}
\pessHexLine{59598015580998d1fec3b2d60663ca00f846e0aa86847ab863f18841897d72ddc9b72d4b6d361896522493a1f9d495799d6e1a32d1954db0bb007ba45fc755c052624993c3c31f6bf5c5d94a3334c2376a129a8435e872bd93ed9e3c6fc2756e87159ff1b43a2661e4ad0b2226092081fa2ec027296f88e387d6e58633ab0a031924599ad91a6e7e7c32f11d5eb2efae2d794ed43e5503da06580dbea3dfb430}
\pessHexLine{8e14634056284b494a46767a06912357ae054d2fb4d2970dd636e9328bc306e072db5e66b2594e768a817568c1e4c13e8bf7c68872be0e090e7abc0ffab00338b909ad491a5de40ff6ee39dcbde170ef86adc4437b176ee3d1be8d765fd7b05935eb85335ff910d25d53d0b13d8db1b5da82baa8d15b39e5c84fb03dc6f6f8cedbe3e6763ba3ff925628bcd3e83d8a155a0e3b89ac1bf2f1d6b619dbf49e7d76}
\pessHexLine{66c7fb6e987b88d6e043d8c9c750982c35a49686e8e759488b64d7df7add2af696e736e36d7e4cfdba6392e5a67e3c04a34e908694babce3b542275bca9806c4456137068133f4f3c121feaefd813162dda0e63e5ed7df63bf51d538f333131d5b19d5103bbc9d61a91e7a504fb37ecaa26b47f7280f86723c9493a17c309487437934940f87f21374915ce67f656f7338079bfb3c3dcd34c5f5759cc950d7dc}
\pessHexLine{bb2fd7aa2252bd340ba9bbd3d77df68acbdeebe99ba4a8745743f0129a3465681280a5ac8a0dc9ad55be9b192ee916a7ffcf6af74e4127dab3645b3837cca251870e0a5b371e3935f5dba5270c8e2ada47fefbd5c73b6bcf1fab5e340ecc9e6434cfbe6447d51d8f720eb582ea56856b63b7ea177b6d82c38d5f786b3b9ba0cabbee9b3564c157d2356856036f75047871a31b198cd9255df7d42821dd2da4fb}
\pessHexLine{da80ad26009dfec141ffd2dff2c64b73edc0663ea59e5693df3cadbe49f09a12590f5a5c63978fbae3c181bd07e9c0b6f8617608fc53cdb5dde3c83431c1dddcba510c37f268b0a5a0241553b95270cf8eae1a6e497fd5558ea09f56a850780e105ff73234f83a3cc82447a6e1d6bf797b3bdf9a0751a0a08b0efc83fe1c6d7df4863bd096a7b3d80277e0ae9956ea665a3c01c093f35cb823dfc73f93c5934d}
\pessHexLine{b852d5684e178a22355964e7bccb73dbef23a29be117836fc79936ecee99c9de38b427ca707342f86e0c58fb8efaf0a9d7478ebd069d210257efcd5958c30360caeef2aa1123299660dbdfc86ebdf1b8efa5fc74ffe8a01d11774e049a62fb00a17dc890e029c7d00913d925d87568dcbe9eec98675eeea5c8ed655fe4cd9d71d56d0c8937bd76bb2b7e64ed36157b73cc7283da66f17273e8ea98048a997a27}
\pessHexLine{07307e8910d6ccaf47cd36d7d6731fc774cd638b5e33c845b9eba674e6bc8e90b07f9f34fab3dbb8460577179e890a321386ddba1d00d09097dd25d29ad28eb7663bdd1b1e4db3c2b91bfd7118f04f4d38bc3abb92258d655ad6afb1de9f1c10e6a76e463453321e15346da08b3efacc962ea407745381b352e4910045bdcf4f960fbf7d5be975c87548d8ca4b31c69f54b734d99c7e1226defdf00feaab86dc}
\pessHexLine{dfbffbe19fc4d98edfba8d78fa848eb91e5c1073332b26cbe68383bee38bf0da1950a38d036f4819a95ae9868ee5e4b56ee99ad32d3ae5b47b8ac9d9f5514cfd479e55df3c71d862a550eb6674b243090d2c1609db0148fe499205335fb742ed20c18b770b2e3b37be6f88f16c2eda1b68baeec136e84a667a55b797ed5f06bc276b5ed3fa7c47e78772ea6d99590be7addcb359d6e3b7422d239856b39d6f7c}
\pessHexLine{ff4580ff614eb5c15a9b3303b7969909576b09f1ef7f99de61bfbdc349b7edf4ae7b8b9d7b1bbf3f68ff42223879af02e6a9d96d6678f5569b5036e59acda6f1b3885e4fc180f0f7c61f9efe17504b0304140000000800000021004b8959598f0700004617000027000000416e616c797369732f515241434d436f6e6372657465547269616c486973746f72792e6c65616eb5584b73e33612bef357f49e426e}
\pessHexLine{71388fdd5c9c552a1ed9534e39b3e3572a5371a95490d8921893040540b6e5646ef90949e598ebe698df907b7ec4fc9274830045d2afb5bd3b551e91e806faf5f583c88a4a2a03dba5c8d73ad3c9e1d1f6f0ed50965385067794b8d8cbb4916a1d04cf9ffd0d0e146a54e708668150a0d02b852968c4548328f949a8e9024c363d43a3894b181053b31279be869c588d0c648930130a523afc130d7265aa9589}
\pessHexLine{419f6555959573c8854105da883912b59c2208b8c84c895a43a6612657659ac0b3e741290ad495208683dde3e3aee6272a1379a3baacb0842e5d4c72ac97d8c82ef16041ae988afc3aa5e51038429da52b7c238a2c5fd72276b0d4f83a730fdbf95caacc2c8aafe898eeca89a8108eadb35eafd2391a385c89d2ac8aafcb6c2655712cf3735441a0d18c6565325942212ef7688399a020cfbefaf405ffeb311c}
\pessHexLine{e174072bb3807f1039084ad25a16e45d6bacc629f305412ec936c84a72317b37ac54c65aad616b002f5f4430cd85b6f6ef2e29704c08fffc1db6e0645d6144bf3b38cd523e7277094c18c0d0ef480cf174e941702e2818acc1f7ef610ff6dd491fe0f44d56323fbc1fc1697bd3fb51001bea5e8fcaef9eb6dfa3ed8f8280cc3927083144a5c2827fcbf124237486152c493a87237c573bed7d44169134b06c4c}
\pessHexLine{219e0173d7cfe16c558284c1e7e45e43c8960cc505fc0025c3989697f4ac658170c96f15e5833dbe5ee2c3073059930051559c02e2628ccbb19c8d2f309b2f8c260a49c04b03921ea74233e6ad0c7add48d15951c1a9533176eac5ce0b895e150e04b153606477377a59031f7a465cacf27166d0fe5ea192237b8ca21ce562f00c8642511a702598654a9b3a6529a3172e41b8204c2d8f60f0497af524bca4aa}
\pessHexLine{40feb8206d025b25ec6650a24ce0b5240fd79c19b9e30cb1622999025a986754a920454ab7144be3ca87b60521c5990de3bb892d5236e02edc7bf0c72fd08a79d80061bf4771cb9d1dfb518789824aaee881446c402292573e8470333c4291bc8c39b851ec90e2787dc00b5131e3b23e7bc24bf526cb3e495e46f124791545511074705e08557be851a65b259ce8b0e349ca8a88aabf4c135da6039f2ba1e3ad}
\pessHexLine{1a52d4ac2d5b6bb725015e5654948840205412de040ea5b224b6d32671e3b62af1b5da9a9044779485b57b1e3502097a73b5ade650258d449775a2c93a0edabf3efbbcadc09d9238968da4568dbba004d6ec6102307cfcf1e70f100ee9f540286a57d4d934580e0a9c984c149ec30e95d79f888378ada7d24cd1994341b8f2c949594460feb224a4bbdd519fb89da68a3be49049afa9c49f1d675748dc11fcf9}
\pessHexLine{93177508e1514b925e50ebe796c6c28e3cd35b26dd2eb9d17b57a8dcf68c61728cc65059d08d49d6849e5d1b36861d0980700786a45de4b7b98e0ae1091cd03ab4750dc3ebfb87a45e6553938dd0101e6e0d0ee128a2534f789962ebd01d5a7115b5cf12d5899d4e9809c2b7105ee8ad01bb2994f4605dcbc239b37c27e1baa2bdec3a775aca90723e653ab3c2314d4589a2ec1dbacc996913d81a85ec393f46}
\pessHexLine{b85cacbd396463c80dabdcdca498ad3b5e58a3119d6fabc495ad125731baa3aeda36f82a61899b32d14df98e62c356c2df28d3c9796c7ab785dd99d4a36e24eafcd8d4f82b72e1261ca41781c203e7f4dff82d752e4af16ae43dcd506096fb3d9d134a526a5c29cda34d62d28c25693683f00cd72e25205428d25dee69d6ed6e2b39f96cb3ef2dbfddbd49d636d573611dd3ef5acd20b443eb3752a53547524f}
\pessHexLine{dbd79157a7dfc182ea5a52f1ff5e00dccca870965d26d47bcf389a56ed7b0e1c4fa5b229ce07c377c9b9c8ddf9cdbc24133b7339ff311437c1f3106b17883a38ae727059f8ef02f425ed7441f6e5847dfef1d7ff844a70ee8b9caadbb8a29a9c245152e2271f7ffdadd5bd6f4923eff21ed8c8dc468c63afeade7c1557dc942bd794fb69579fd36acf2dcbade39e600af4b46d12d89ed0e4f03d16a7def36d0b}
\pessHexLine{1f97d91d35e2ae0be30ec81df1013ddda248d58da28111a5f3eed296017a1afcf3efddfe77bd9d58a7595ff896c3cdc0313d1876b6e5d4819aac6155ce649e52ab6d77d7cf80c6b6b9e841efd67661a3c25fd51b28d6d9e5e7e756a7ab6d67e6e4a52d6ee4039a3c5acbafa2bb3b9d3d1a3a680e79638368ff7333b45d305ad87e54389ee8d44d12f4c0e13de4a56e320206f787a2ed1b1f103f46f015c30302}
\pessHexLine{602dba230c8f4cb6aeb94f998e6f75c2b5a999ad724deea8b2d3ee63c3b610e7c8a6f29e2f1cba5b48b2c75911f558fd3f80bb174a36b1d08df535fcb79aba704b0560003887c09b8875e74f888528e9f3d57ffbfc7ff2b45671c11a2cea6c6cf420288f81bea2e99db45117777fbb8c36acf643dc3efb21fc2b4ce73cdedc3083b766543f57f7fab55fbe5e56b972f0a5c13661b79ce775d0f9d35edb1b04be}
\pessHexLine{a7223821551323b292126d26d4336353ccdd3316fcb9ef1c1b075939cd5729df17f2763b4bc6ae87c5f6e6c1e585bf48a4a10f2f71bab2fad108856a736560a53ca18938973da88774ef29fa8377f7e3fbc6be7e6f9d6b5f0db0854f2dd0cdbd40a7ee5d2fab835bef52eb72d2dbd894bdf6973f8b883b171a71f7c325ee0d5471bf0bc556e73b5589db859c86607a452a8fcbd80f48346d6099f2df7d37cc7f}
\pessHexLine{01504b030414000000080000002100644ecbf2240a00004c27000027000000416e616c797369732f515241434d436f6e637265746556616c6964617465576f72642e6c65616eed5acd8edbc811beeb293a072fc898a6479a750228230363cf2eb288b3f68c8dcdc198159a648be48a626bd9a4a4d96c6e8191639020e73d2679ad799254f50fd9a4488dc619ef21882f26d955d5d555f5555795265dad795192}
\pessHexLine{f39c66372215fee5d5f9cbdfbfe47958b092bde445c1c232e5f9efd8cd68f4f4c92fc8150bf96a5d958cd09cb01d0d4b22aa40b0f289a85664c96ec8a2e02b929682ac69b8641109d29c16376445c51278225209364a4bb2e005e145a4169520f812d29ce7694833b2e25195d1826c6896461475f0c9d79cb0bc5ab182962c1a9534c81809795e1669001a0952725226f02961e1d2274f9e8e72ba6202f460e4}
\pessHexLine{cd176fdfb60ff78d12ccfe005a8c467ccd72f20e25e2fb9b82c7055d91b7699cb3c8fe8272e0992ffcaff292c5ac509c48725ea465b262651a1a6227e03c6334c7557734022bcdf91a8f02d6d8fd96d1a20c18054b8d9f9de0bf0e0198fa82adcb849ce2da685da41b5097446c41d67cfd026cf8c72dc9c994dcfef91f7f220e554f2e710a9a2fe1e5cb3427b90b0f461da476f2c7bf826fb31121be28d99a38}
\pessHexLine{3eadf5861730a7288903d2bf61a1cf175fd312f826aeeb92b31f8798a27493468c383c8b88dc7c0c5a2c0a2612d86f3a03259ce574061f4fc02437708210c8ddc3320bb6a2691eb1c2123be9133bb997d8fef3d163984e0ed2089601547af47be692494b3f9040fae94e5b74fd349ff79f35e23923f3769488245d94af2b88933a4a54549820206a83b12db225814611cba323443c6b89a865001a3938127240}
\pessHexLine{295e2f5e720c920024bc005cc08976f0f82a05d3aaf7a9b4cc1bdc34ba60b9606078c9319deedca793d9deca8edcfee59f430c8f26b3c02f393a18d40c6e407848056489809cfde63911e96a4dde77793d20f7e1db7c55657308eb79c61665eb23e4a539f87a2157aef78f0ad09c43ceaa581b9dc9161ec7675b7710a82a2c24ab301fc9ed87bf1115ab0459076da79893052485e99041ce26dfa28c0428f42e}
\pessHexLine{b8ffac03056780db35fec95889fc02adeae84444a528d767b0a0854b5a4967c2f0ee9d762e3a54726ade3a00f798d30538128c9ec3e62c130ce059fb39a11b70c896c3499dc9146d8d6757590fcc84ee5cf3ed3c2be7f85f91c64969c5af74146415e932cdffed585a0ff87950425e22b73ffd2b12de4adcfef46fb96d13e001d901990c2f9e6737e4bdb29167cce0d567f274629666f35eafd5ffbd57896f56}
\pessHexLine{e50944cec33966452b359cb85edfe7b16bb1ece513c3d493ab07162607e59d0eb17d3eb4f04ccb03b5e73fb0824bac152caa42f6ea9d77fbe1efeaf9e2ab927989d7dcc72a1010a244463d787b7f15b0daac4a775d9be8d8a65189483839dbaab0217cc562da9b2424ed35d63f4f007239dcdb640b9b3cc9d8866504dd52c9028570c898a6ece1105650dc64ba3c92e508a65428916498d8d94123199e25e01b}
\pessHexLine{e8ab1341f1659520be64076ed0f547f2feda2373327b8e01993f1e7bbe48f318caa2a11bcc03e17e46e12587d09522e8744a85a76ed8d9f31ae3026a31348d86b8b39dce207d28a4d74480850c89cca90c5583fa9a749d5532679863f42b0ae0200eea086e285f7d213790c9c107da1a39aefa0ec15465a5be51c100f223af4ab08383eafb740dc559d40871cd1754a63185e1438b8c4c22d7479a87aa081e4c}
\pessHexLine{e75b61f9ef63927ae716743286fbece0c0795c26b3add04fa670e8cff1bb8f4defbb5666bfe8f1e656344ebf50ceb0123d7c527ed8db4a95442c7a0b9d01c8d835091a0abb4af615f83d663954f459fa030404586707d82c1319993904d7cca0502be5b5e3e76372a8a5d7b5dc07d101910dbaa48981804a03b5325d75e084e015bd20f921ef1bde2301741042a08c5317702a61ba1697b981659877af5d45a2}
\pessHexLine{bc82440d880ca5a193b930115a4d5db840702b2d8d87f168187689cdb5c01e6f28106b4fab7fc596bcbffdf057b8645bf7a4eb8faf6b1ad503cacb59155eb2cc22beeffa252823e0bac63d6d15b0e59c9a735a19e1a848ac37069fd7869666dd292d4415867e9a7f878e76d57113e18f6d05425a40f75aab7044e23ab28ea99573dabe9baf0bb648779de2485b08d59b684eabfee80247ca5179f02830d5ba1c}
\pessHexLine{46159e5ddef198528d5bc384e631bb877d1ef778733e6aa2485adc03c77b184fb631e720c46c5b2cb2fd448e5d9b68a7f183b95b6745a73f1bba4a792974f6eb5fd659faf1f8a82cd7cd71a8f1502aeaf165738be2fec69b3ad57456bdce956b1c8ae7d64acf715b2f4d94fd5425b46f40b80621021edc84215d97159479574afcece4e730a03149677363496dc8012a634108fdee4ac7d469e26155ab62b3d5}
\pessHexLine{5aabba76af14742eebee108769c3539cc9fda73897f79ab8e0f6f79ce3f40d21d43987660893c131c45e63ad04f5f5d603263b5876e95a4a316866ab7482efdd4c8db46a8b2f650586efbae6ba5435d9a57ad5316f39f812e5b5ba63cb2c7b37020a7e74d9144b56f43632bd46c0276923efd52a1eddc12d93fe264d1b15edd881899ce5eea324ae6811113d8ac602bf885979002da787d0c2beafc0311d610f}
\pessHexLine{361044032b752743a3bfbd11663fcdf878d449b30d60eed4c2dce430e6a498c171d689ec7f0ebbe29806286ea65a94041a8f7aa2856b865deee4fa20fe95082ec8c92cc67e8736a8354accf6c6bb5a5ad0d02a3dbb94014a3c072a6adaa917f012b480ed3431d97bf636d08d276cbde1c49f7d66a64d0e9d056e2fdaeb7d3c23e4679a180d668003a39f3b2746474d78622fa15e127857501ee095ba61456bf6}
\pessHexLine{9143c260df130c137053f2e2ba1ed8c4d6c0c6fad9659e0920ddeae9cd1593c33bfc91080ae94dca2bccc4a284607f9a71beacd66491d158fe4e256d2e4953f54b0fb61bf51847762bfb7909ef138d00151b564a3a38cc51e9490e714ebd6e803552eb48688d2aa4320706150aa883badd13a3d016de17a3cb8337ebd208dadc05cf8d7d012f354437ea756383b41e65347ed2b567d70a6aeb03638d61e02e67}
\pessHexLine{1b57df2b76a2049377dd6664c6048d0706038bc069f551f0002a3edf25dae5904cd6b2b1c6f04ca30a5bcd9c04fab74df84c6308641c5d25ccfad154138fa2142321bbf1c9b994832573460396115e950295473ef9132b20009ea1ab84482239dbc8382f36e986893ad8b5d8bb8ad5ff22f0e5bc042f5170995538699fc9fa4953c5783f01558311bbab4419d850aa30b48bcf3e2a9daf15f064350ae0938b7a}
\pessHexLine{4c889bf5434e9be44ed01d61a1ff29f8f5d6c2351aed40b27dfb60887c74a931a92ed3e3c3aa9ea7a1f7dbf33435e991b78189bb06e90f117cfab7ae58eaef827bb126c3618748f856ad0d6f33b33daffef8a23e83352daa49e08ebd76ed0e459f45f9c144092628ab2807bf3a43524dd1a347501b2d5c8ed0f0c752d0b435c353625d95f554bd43ebf6a60e8fde6915aae0a13dae49850db672c668a86e5dd0}
\pessHexLine{348354798fc6e118281ec6db02b4630f582a4a79ff2f0e557178ad4dd0ad7c0af6dd5e0e1ebe908e980bdcc3c79fa8d2307eaf6b0b1dcc43954512efdf4d7d6639e6c6fe44067af8e43f088e3b1209c6113c01a56ddb114e982979df6250b90eda072c07eef823b2ff00504b0304140000000800000021002f77bc60e70600008d16000024000000416e616c797369732f515241434d436f6e63726574655769}
\pessHexLine{647468576f726b2e6c65616ea558cd72db3610beeb29b6375174188b8d134f26ce8cc3e6e7e074dcd89d1c3209072421913545b00064896e7aeba17d809e73e94cdb27e8bd8fe227e90224415224556712cf4422b0bb587cfbed0788c92a675cc26946d24224c2f9eecda9f7da6359c8a9a4e7a44819892693fbf7be82efb364c1f80a824442c0d65924009f812632a61cf218dd439202a724a2fc00922ca239}
\pessHexLine{c5ff32096c01683411944607ea1b48c297541e00c922d8c449184318d3f08a4640a28853212011f0e39af284460edcbb3fc9c88a8a9c8414ce9f5f5c74b37c9b44327ecbf8d564c27045e84c5e9220a530b42b78434512ade90bb24ad202ce936b264fc3502dee31ce692813969503134c5dfa2c5723b022db57947019502205cc8f0ed5bfc904b7c5385d81486ea8bf5aa73e2e3bdd42018fe1f697df2dfc98}
\pessHexLine{6e6785e5a8f9dbdffed8ea2f76a13fe0f10904c50480e439a6f22d917a184338ab9ce338dfc0bb9c6d7c44e73d3e22ce217e006044c060e07e28e3e1238652fe65063a119e2c63093e4cd5782a7d1d5ad074015bcb49a90ee4c3932688fba149cbc4923a165bf8391318792107e215164c8302d02291c975220b6b0717cc7f08177b04177bfebfc8c4e49ac256f351d90eee51729209bdae9a55382232eaa344}
\pessHexLine{46a51cd1308970c370f8c4b534225311b30d6c87eb851e6c4597c4b2ea148a3d29145f94427187146a7e8875182a82e89906fb942d5db5a07644f00df45b474d99d806eda0f04322a8801bca99b23b39c4d17fffc12aae7278a746df9703744bc29a0a7a1559fa7c7caa0a34580f4dbac935e189eecd9f360298c045ce122155623fc3d4c3c773c2b1e925e502b485a564e81e5ca27ce4eb204d426c831c482a}
\pessHexLine{582d474a5950769079d11a9528e7098a86960f434254209d8b80e90daee1391754ca245b0a4443637ee3ccf1ef9aa435ea9e83cb94e8dcfefa27cebb7b66a7c67d56195a039635ca9a38b17af49c759ea38afad5fa394725e3b2d003ae79ac7d72cd33cfd13b3cef7959483051dbf2b6ed9b9d80b56559c5db4f7fb51aac624b5941daeefe5a5078c56b88ad030dde9dbcb576f890b79c7b7ef1eda7bf27134c}
\pessHexLine{f99a480a86c624a0a9282d54edcae71ae0b96b7bcec620dcd661c7e9070b8dc637019b3113f5a1096a6f04ee245bcad866f5b76e29c9eebad3e3197aa328ba1f3c27425d358e4637825d9f63cc6353cf86bd883a928ed88f1595548ab08f48162a61d7edca3254ce770663d489f74024a813248c49b63479d67b7ed000897601daadb3054ba3564bb6a16a41e991bcaf3ed591dec05c0d5ce0b329deb1edcef6}
\pessHexLine{218d295d0e744f1ff29a16b34e392d5cf67214f3daa74b814e11dadcf33a80ef12c96be13a9c0c3e5d1ab0fd06b05d8ae6ea4a52c336d54f0830187454ada15db8a301b20ee0d56f533582baa9079448978440c29a304839f3dd0963c684822db2c689dc22ffa647d5708cf6fb181bdc91b161c3d81ab43e2b03925d9db165ff1c985e25ea2087d72ca2f5a9301578e30be367e8031edc8032b11cbcdae20555}
\pessHexLine{3857b430d054e7e9fcd1209f078ad13d9befba4e07f57e3dd5e6fc90a68ad2759851e80dfbf751ac43f9c166d09dd9a2ac374e6cdc4895e89dc047f3b364853f3b1a48aaba2b4e8af54ac9047e94c37673d21ad1b05d837c79afd1cb6c120de4c7eaf83b79aa97dbd195eaca5a2e04f3c624186fa5b4742bcfc9cab34a51fbd724aeb29f77c460b8075846750f106d51e2aa52e7e58f9891e4ab0a5777914a03}
\pessHexLine{dbf94f5b372244d742c37927c5cab52759a3b50dd611feb4fb9cf26e188f9e69af7e811f1dda474d1f7d3d6b4e0677c65adf4da175488007b3160bdcd9104f0c23525c98944767eb64aa26827222d412a20674fbf4225693ba3b2ac8aa215a0eed5c0babc94519bd3a247a3cafac961dabf126adccb5ca9cb37c9d12fd8355df9eeb2e157aa79d23d974b0e849830bfd7d6a53bc2afa07223a10146f6adaabc3}
\pessHexLine{231371312e36fdae365e4279199168a1514e27a31a24965f246ee287010d2b67105488356f4e866e27f38e18e081553bbeda159229b1033bb4239bda0b7b89bd0f46cc5feeb7b5b4fa68cb17fb2c2d58d676cfc7ed2c58d456df8c5959406b9b67c3361698b29c0e5958fa30d6f367bbf3a473a0efc062c71db9a9ac8819535a28483313d633ae3dd8eccabc75e38d067e962993a831a12326b4315974d35934}
\pessHexLine{33cbeeccb299f17190f40eaab9323b9becd7fe97fd5b8cd24e7fa35e80dd4d6c95bd7e5f66ba0ad339ee88ecc396c87ebd57648f3e5364f38e14766e41ed5363b7df83fe35c99dad58b44ed7fad5403e7eb541fd1a348c7a97d566cfd89179e74ed33b234d1b2ed4bdbced59577d33220ce56b2bf356446e987e09a4efdc8e63b5da6167872d76f7c7777fcd0d7a6a22b6e89d0fd39b367767c3951679c1c6b3}
\pessHexLine{6f48007b09ab82d947dd1f3814f9b8effded7f504b030414000000080000002100d8c4eacf1d0800006f1400001f000000416e616c797369732f515241434d447261774272616e636865732e6c65616ec5584f6f1bc715bfefa7783d04dd65e895c43a6d6a44052452090a59362db18500412186dc5971e4dd99f5cc2e29d108101445d0dc8ac0414e417a30d01ae8bdf7f4ae0fa14fd2f76666974b4a72d0f4}
\pessHexLine{5019f2cedff7fffdde1b89bc50ba843dc9b26b234cfce278af7f34d06c31109a4fcb403cb4df67868f16aa3e303c3839895f544c9655fe072952a5f31395cdb90e82ad47bf80e34a4a212f60a2ca194c3493d31937a05278caf39cc147f1af6021702bd5dccca064938c83e13c3171309a7198b202984ca0a4b192a590152b8592902890aa04214d81d2da7d59e513ae89b6d209d73c09a62acb84c1e3c851db}
\pessHexLine{33a9b8e209144c680395c1e1e4daae175aa93486475b81643937059b72af59adf6be973d0854c1250cb8347c5ff8c15e76a134aa913f650b186a356113819c4b31eda3d05a6570af852ca586036c9ad82d7ca654d2cf983170c2999ece0eaef8b4221b04815472aaf2a2aacd3675cb73a6855d797df30e4e610f9ec0e8bae05fc0d9a7429638829b77e7abc9696bbc771e009c3d1512593d272bdadd019f8a84}
\pessHexLine{281ebcc21370f64c499e17e5b5dd6c26783750b9281f60b3f75f1042bf06e816a5790efc55c5b221796c9cf1b1772dbc1ea056b77ffef60b08e72c3338f9949c01b75f7d43cb11842ff935ae9efa95b7112a0610663c2dd70e9fe251212fc976734e3b95b4668c7fdf2cd21d7f1d898ed985e69c38defee54b105d20468eae8860d7cb23ac786fa3089ed89b2b2dc0eedf7efd1642af8c5b4632513c653a8127}
\pessHexLine{bb1896782be325a428dd6523f0bfbf7383c86a86b3533aec995fc63bdd7ad42379676c4e117fbf5229dd4c2b0963fc3783dddf5931317693985f956d9b849878177a4f5fb8ddd494308ba2f79c3098b078020956325559d2521ed7f402ce6ebffa2b29627869351e8b9c5da06fd3f18ae61825a7606445915daf1dc628a02fee09ca2d58c26c8913352919dae6f6877f88cb6ecef3ae4eb3db1fde919afe362e}
\pessHexLine{3a4e715eb83bd642b3dc1ab175281559c9359dc25914f7f024bf62083321ed6e7a0dc6111ed5c499ec49b6449af14edb42b3a86bed8b70631038414954ea2cedaee2a98b577ae7287010145acc59c9a1ce00b36059a61606e5d268fcd7fb3ea13bad8cde3f87b08239ee100485cf0b8b92fb4dfc996a3ae58821958dbc7a16220b4917f06ad4c49df79a3fe45dc6ca92b2736caa7c6c54cebb9b0be4ac4c4846}
\pessHexLine{38e8f5f3d4c7291359a53979cea980eccedfa3272299c218fa9f149dff9f15f53a384d1b440e5fa0e088ca2b983a743886a3190db73f39c4e1445532a92166d18543d4e5052c70fa77c02fce3eee1c462db285b7c7cdbb7b900f42cd59726023b8c5fdadfdeed9ffbd194fdb34e9d2313722a9b8bbe6d12724def7dec58aff0846b6cc92976be39b5215c6965956d7c9189e295b86b1aa57b234c034c774c652}
\pessHexLine{666c154e780a1a93291cc1106edec0716da575b7870e04c9f9bb1e308f7cc253b038383dc59ddafde144c8840685c5be458d7b896d7a9ecb9155dd22faca660bb4a03bd0c776e4c842c58afc5e04872862e42bc4b4aeddb88a1ef59e2c2ccdb6454748c8a98676ab330055c610c31b77150fafae1bd0f7ac84c45222b05ec08fffc4ed78e7f6ebbfe1a767c384f8d1daae1ff49a0c09c9b00f89e7345e17d48b}
\pessHexLine{192fb8b8982108521220492a76db4d2e399cae13c15485ed0ea9b88464e925a1e2d28ab86c49b8f4022e5dc5faf15feb985ee3aeb3be37cdbaa845cdc1e1ee12c2fb417a1959d48fdec7c6fbcef3f9690f8e6b1f592a48d591f17e71e97080e14e5da9ef5b5a2d29853cf6ac5cabca0097aabac036d8f7a94e616ce9a8e30b70d196d04748b75a6f625dde60f7fcaae2b2dc24833d6ba2729852fb68f36a2dd0}
\pessHexLine{7c7afe542bd56a9cb40d80cdf689b6b0b1784ff3843147371f3c64773d23d2eb8f3eae7d87e5ba1a0c1dc75f34e153b75dbb2e63dd6ef4b37b3577af6fa7df1322d3701bd1b61fdd9390b3a1c5eb210d7183c608038e860d1adadfd9ee3dee84fd0f7b1192b1470704f304e8d8c585376fc8f8376f70daeb0cfc651b4547c2d4725f75a188737a0184356861c64fd5dc46d45db0ba8a6ceddbd97aec096a4ead}
\pessHexLine{116f5934dc79422a6ef5ecc99afa4b5e949431ae455d8fff76e4b762a1b1f68ce1fbcdd387cbae23413eb3834b1b2c77b4f0e6ff808a1abac31fb553a7437febb0a63fa266a043865b4777b2a999b28c8ad4e3eddffeba33fcbcd7593f8277469dc637336a2b3630dc5a833cd439deb8db089061a01e7126e9323d596b6314eb868ab07da627a9bd042df00b73a65ff2a44ff5ce2d33bbdc36ec1258140b7382}
\pessHexLine{001b59919c15867765aab1fc23e7c7f037bdce305a6f797e26cc37886e9be3a342191bdaeb126c16d9311e5b3554c839a05e774c806a2067926ad7e0f31e7cf2d0a3a773e810d4322d67f4d700a2846c3cf6afd61e7a360d6c1d76dc30afac7d2c390fa62b5ab589362b89bd8fe6a2745ef16bd27145115b3b4338788ff977b63e6e2c483fae2e62ff30a7ae50a4e9ed9fbe447cb806b49840f013e575e49e18}
\pessHexLine{0d75ca239fa014928e9c13639cab84ac8a4fb0a1bf52b7a2ed3a46e2c525a2bfa93b977ab6f19688e3ba205ace9444bb0fbcb86d7292c56cf6d798bf02d9957532fe4bd260e3c96bf5e98487f6ebdebf033bc6b0681b6c43cff019c34759959128f471b073884ca25aa7cc3e1da52ac717a5757fb49245f38297c2368beea53c264fb4dcb0695642e770db0a86ad387a86d459d1ab43078935dd42fde2b80b9a}
\pessHexLine{779a86da672b00ad0dd914c855fdeb0316a0d1065421def93a6453b309035f71a8bcdca316e643044d196819c5c23662ab8750c4c61ae75af1e435bc1343fe8d834114045c26f4fbd05fcdfe03504b03041400000008000000210089932eae4a0a0000121c00001e000000416e616c797369732f515241434d447261774361736554776f2e6c65616ed5594b6f1cc711beefafa81c02cd30ab25b57a2461bc0e}
\pessHexLine{68524a048af64a242202043d989de9e534358fd5cc2c975c41400007867c0b02253905cec1402220f7e4ecdcf523f84bf25575cf63c92521cabe4496c99e7ed4e3ab4757b57432c9f29236523f3e2b74d17bfa6c6373e73759166ec67e5174f4b2e5addc9fed4698ef74566fff8436fd42519fb2313d5149e2d3fdde5d1ae759423e8d75aa4b45b13fe3e5d21fc58a0aa5c282fc34c47a90a541ae4ad5f1c330}
\pessHexLine{574541a10ab250e53dda8b144d533dcef284b0a2c329be0b5590f2834868dc0291a09cfa312559388da745afc387c6fa548534f1756e989491d23959fa389f05c134a72c8dcf48a7bc4a933c1bf9231debf28cc7d9b847b7573ba99fa862e2078a860f77771bc559dbbd59d6e9641395d2964a0bf599b6838df828cb7519254fa0f0aef2f3207a78aa8269a9b3946a0a7401e34e0a14b26432adf009787fa7e3}
\pessHexLine{9765ae4753e077106701f4d46951fa69a00e490e6accf520f0644b053ae4b39dce899f6ba1f2eafd3bdaa70d5aa7bdb3897a4d078f745a6244efdf1d361ffbadf1c66187e8e0894e21f717398c20ab35ed872fb1830e3ecf52954c8014b637ccb6c0e7fc0f7f7e4dce891f17f878c490d0f9d77fe269979ca7988344cdc4b6398151c4c3b54fb6dd869e33caa669c874cedffc9e665ddaa6f36fbea3a734c3c4}
\pessHexLine{3fcc6f7cff6205873a935c9ff800295463ca66e933eb2cce4c588281aee471edc0e183b43e80bee7dffe5324d6f45326db753ef7cb1efcc98b4bf258b65e99fb69e1b5849ab9bd3baebb74be7ffeed3b8e89dbf4595646d615551a4e32605c50e0a73452d6c7e1fea5754e485df9383bbe86939fa8b4ec688907cd7b4767e2aa4d0481106203633f99c43a3d92657851024f836461963424e1cd0cce0b352987}
\pessHexLine{880b7272e587c620fffd6b0b11b6ce86fcfc62222ebb0ff462352e29d74751b960d67d17e8d102b835e2eb3484571a809df3375f91df2561e9ccba2d0b09f04f615b784085216917696140459628cb5bbb2e5bfd87d2322a80182237d1e50705c4a570d069ed6ec01bf827c6c8433f2f5395179e4ebd42c5886058e806301b2c5fa8336cdfb751f2dd75e09ba5c7e931cf4f53c9183d7c72ee3841c2c5a2252a}
\pessHexLine{a7afdc28ab7627e7ccdff9b10e6ddce92e19039c7ff3778b9e841f8b599966201f35b6e4cc2f2b0c871006b12a69175e4135426c30b19c53fbe612430a8c0d122ecd851c3bc373034b01ca8e0573c3edca52c2465aaf2036786f74e524d1f35ee0e7217c63d70c58ad476d431a2585f3dc051b436d80380485a0cabe18c357f28c763b46bdc7bce795a6d555c1ea0dedbec64ae403e9239691a3e53107c8822b}
\pessHexLine{cf2fb97c0f30d46e2fc6b96abf85de1ea824b43c13f8e7ba5914697e30f0cc40cb9da3f2d2309aa6e32c0e1bd2c86a602b4bd9a8f4e104c8b151dc8d7224473eef1883f5b0cb1bebb8c46d9f4cf80cf267237aec8f540ce1e7bdfee0fa389ff7ee5815411cb47beab4a4286f4849ba04a58183addd0f242658228d85422e1fc74622a1aa4e517818b2e77ff90f45b1b5fe183547cbc850958dae715ff48228cb}
\pessHexLine{0a65f7e186cf50992cd9d86f368ae8d1b8e533d6f68e6183e4b6c4679671f58a890a6a8ac5128a56a016c9b65b2d137081e6582f4f2e46d0c6274dac683aa6a885e3ee74c4e95670aeb39a8de61e4bd3d33ce1000b08509c2589b97b713b1bf8c774ece24f254d71853456c91b895327cf65f21457c853d4f2885330d8ed6cbfc1228ca729380f3eb5705726ad74d0b5d4cb81ad4878f82f623230c12511a34a}
\pessHexLine{84e7363238ea50539ff474e21f818a5d96dce664ad64c9be2162ea3145ba94fbe02bbe0f608241c6575f5ac189e5c66781618c5ea0a94eb1a2035667acf2c7b67aad3d316979a291616c5dd0bae3c574d68872cca21c0fc6660f128cee2244b9fae2cd6181b6c594f8074cf85066f3191d84e8463cf5d2938801b96e0374a388f8369fc915fa17c5e49f77994ef7d79ef96b187dff6fa16981e57bc41360bd6c}
\pessHexLine{ec3574bdc698ddf6563644d7961a6626c8445290359e9951841fb7f0f316a9971732aaee7a56e5967139a58a089c519d22cad07621ef3f37ed5894b917881c7f28915b6d2ab7dc1acf28e946c921e77c2ba0892198ef28dfc88f602407e1a85eba17f5bab136f688a18f134dceebb67255979344d7816bc1916c30e2bba96c4c46c3357079ce14ef4d0f820296b88f931ee272697683e24eaaefc0f48de4ecd1}
\pessHexLine{0e0de9fd5b7a56b540864f55c038fb4c71dfb51dca48a7a12ccfd0585637d764f1da722519cc910804a489296236ca925bb5c552664f4c9a97a6959dd033d78ad3e95415ad95d42b98f632795f9d1a3058ccd7b60d484f6ce5f8fdbf9cd3b3de1dd48cf8d5af0b469e1bd841bf2e099d0a95c55b78224744e486bbdb9b29b1b42339f3f48c53c55a9d2324e60f2cbdae45adbb08855589897b572341569943d3}
\pessHexLine{ca6da23547569006eb084dfb6dd05e7833b0af0c24d46e17d2f653310d0285e6bebd3133ef0d68d9163a393edfeed52ed9c190faffeb060ca14d719bbf71a7cfc33574ee9bee32b772a21d7909d8e1e15086434b43fc82a7eeacf5efad389b3febbb2033e48d5bfc7cb08d2fee40dfbfe59708fc5a678e98ecaf6c559a2b4e36aaa58e734776adf6e53161d24bfce2660571a363ae26aad412be60af5e4efd78}
\pessHexLine{282f504c44b8080f674bc65ff657b7edc1c82fa24a22bed5cc63042096c1b1d8b7928c637cc6977dfbc5023160b7caa7e1b3d9d0dfe317a015c647602d702b7351716fed970f56865ff65776b0b2b7f2fe2d2f7ec6c2b7af24daa8701cae3c5bd9a9a9c670961de58bb2d7a5251451b84acbaa87a9921439899fbf50e126769566da97e9aabb717bbad84590bbc2dee83414fe55deb86f4ce7fcbcbf3234eb75}
\pessHexLine{94dc24a52c6de9b82692f02c78f91afdec5e46e3aac6973d9fa97ca8c29d1faf4db6a438655d25dda0f2c855e76e5f6e2f76d25ddc134d5b2cdacd25949ca1755f36455dc60983f53a9a9cda220643e3bc66d3408cc7634f00f744747eaebda0cb4769cb7f366159a4199b2f3839d471df8a5189ba1d42be31b633a5340c323a23e47a6c3a41be76a9f2f34a57d435a54ea7beb9a79762ea443c2deace2b6f6d}
\pessHexLine{fcf5ee83455ffda89bbadde63725942d5123361cca207d6a8ba9abdfa72ea36aa51509589656aaab2e98fa0269ee8779ab422f5ae977d57970af722afbe00279106381e5e3197f8363192fac4f605ba84f50a57bfc0be5749aa5a93af28c289ce49d454bd5042f79b44005a9d3a345a68d93634784b6bf45c2ab4e7185cb7b0e5bb5e7c58ac2989281e5ba60d9b3111bc3269d6d493b9615ee387820c0479206}
\pessHexLine{703637230b431c7e0961f6ed7aa6e2c5d2d4288acaf7e158a2f58a73c704e025c5addacdce25d149c93466d0f95703bae9954c1a01c534cb132f9d266ecdde5232b9be95e5d13c9a38300d23b336fde15adb838d9ee75fff917e8ba8dc41124ccb8a18500d9194cb2c3fb47ba5b3a0ca5860c56dfadc7e8ece3cc60b503631489ffcea535b1b46f3c31614de820cfe64826e7141132fc9d2cc2e9bc6e53a3e76}
\pessHexLine{094d0e33f36df719cdbbdc7196f9541dd2b4e077fa851c3207896b4f8e11a3f5d1cad78c613e367b743a2a0df9ff2bfe61eb7f504b030414000000080000002100affce8757d0f0000a83100001d000000416e616c797369732f515241434d447261774469726563742e6c65616ebd1a4b6fdcc6f9ce5f31450fe126eb95adba80e14429f470814271a2da4661c090e95972769731c9a1f8d0ee2a3590ba85e1}
\pessHexLine{dc9ac2418102457a08d01ae8bdf7f4ee1fa15fd2ef311c0e77b9926507052c2f39afeffd1cc669ae8b4a1cddb97f7f74a0b252ed26535dc4d52cfd4ccebd78e3ec3df5a50aab586717acb92fd33c89b3a9e76d5dfb99f773711017b047c8282a54598a52c9229c8938139fa93495e297a35f78de1d0943a13e55858a6045a8b348a82cca759c55424f84cc842e229a0d7592c425a020721917222f745487aa14}
\pessHexLine{12f6e5b29095f252593c4500d54c99793a24cef2ba828570b641469523f16016e3984c9667704aaa645933128426502a45015b742a2a394e9490159d1b019280101c5aa96222433512fb88bf9c2a40310b5591114ec008d844a03d845ca8931a18528a4cc368a4722053c1723156d55ca9cc40515955c4809e776dcbf33299aa320718cceedfdedbddbf7b5080a03c0ddb4519c24f24f6e2e917392050e9a2e4}
\pessHexLine{0992cb5e6c1e5c118b7e9189fb44f55e1d4d55655eee2c545893c8bd0ce8d229504228964613bc5359c434f2d543b12bdebc16b7c58365ae9e8947bf06eec0937878dc3eef3acf6f5e1fb7bb1f1da8308ef0f1ce09ec40f5b926ee004b9756f6247190641497559c81548d48e7408400c6ca443c55cb9100a6456ad26c3b825da5f06106307b28ce5ffc459cffe98701bc001e2510ea3f14fffdab7808233b9e}
\pessHexLine{3083a33a8b4f47933801f18a499d8933b1f3a9381bdd10e7dffc037eb7c5f9cb7f22341adb314fdb8cf50347410a55d5a80b15ea19e18b2a54ea5459939868d0a3aa245d9ac2169786c628d6d1f70b25231882171adca5ffbfc85128488cbfc0f548e651a173a6edfce51f851c0ada49272e06a0a43b8ccec273216ee2da6560fbb82ac64b001e26b22ce35026f0ac1612c4e7772404a0066b1c6fe8473c08b2}
\pessHexLine{65f2ef6402ea426065526a91caa760568a14a6b1deba427e97ba06cb432ea732819f14ce231d2e2d9b237252f714817b17669fd17a2078170806024533d9552ebf653de8cd00a9198cc631a207142f8162da1b4facaa2d7b146d892e2863a9f9303c14cb815049a9c0ab64ca7328ba8baef07dc9117b5a2706ff2ea35aa90c4671791ff0019f94c655c7dce3cc037475a1d22e9b0396cb95b1230e7dd562f84c}
\pessHexLine{7c356f5e1e3e13fe0cdf36e1d928fbbc11d31cf8fb52ac2aa2555a3dae2478d0f3efffb51c8a602866e7dfbfc649c6864417a89300cf0ce2c96494e66236877de365104a0830e214d51410ba509eb0e1c7ff88993c05cf7f028bad5077003f420522499a4bf1888e3b1635061631230a8ab97874fee2cfb0f398decd4a97a46603ed6660b8ca1e071e69e65929a52a0d2ef19dad823c6c1879d6cfc8f317af2e}
\pessHexLine{779b96dd8c5507f58b350a717d4f8fb59196ceb9568588a00db4026d7d0eabd70532a92e0c13f30e408f600c331f27ee95229459a62b41d90da62025a4051c51b66c7295e88a7c5ac31ef77850c8220a1215e009efe4da89377e2f5b06233c1da4fc0321a8a27d30eeaaf117e486ecd25e7690f2cf0a96463f8876c2e52ea830719891f3d714a2bb7480167a3682b41072a50a02ceb6859d5f029b41359acc60}
\pessHexLine{5b6de6b91de7ad456acda0ec2242e7ea48df807313c549f5c558ef803f2cd03d8733ad4bd5329ae2d085f4baa18aa8030d21806783c68bb684b240d919f9c04a80b8cdeec8847a178ba0cc556848985c8c051d21d0c36f6d195fdd93a0f9183d6d10d8c5c4a147f160c58ea88a5a0d9e35a201bfee1bea86c210376c681142e679b26c00a290181e88a3302b0a35893385e738ab10350c16bf0a205a98857536}
\pessHexLine{d149e4a2d509516655445e416700f511a46dd168525643414f65161d374081c92cc1b36688bd89e13cd06265c018b0d027989dd519e5eda3df6454cbc1f8c4911f38d9428b0584a9993aa111de8accf5171d4e2d500dfc65676c492a0705d0b4d82da09ea8c7e8b371c9ca79e7cfffd059d910cbd1b35df57c7d1530a2bb0a390135032c64a62c682e9cc90c8ab185b54c8329053b00ef2e627a600d1361963c}
\pessHexLine{b71a8deb8734343430961c3419b4a3e70dc56a013a4fe8e21391eb9b9c012d6714675f36bb07a37299a603af89dc2c7d13eec8ad826f5043d7af36f1bcb3083cbb9e04b123d6d9a43f786294d915502f15683c690c91037ccb588ee324ae9622a7ba1633e7299c5322a109d4c54006a4cf147a8c33f3383051f9e51e603748de423918ee83f231d5a6c6edc4295c16e41ca52ead78a0c434631bd3431f0a1e81}
\pessHexLine{85ee9bd703b4055dc2fb75f1495fc981cc33bb66c40b88802fbf168ba1c8472904a8c6bb8053f9f1df9d08c408412a09a68091ef86d812376d9cbc41a1f4ef0318dca6e9d5e38ce9fa1b705addbe1e781bf88686deb88a3e761f6756819839a418b93d27c66ea8dff6d7eab24d9c38a3808a07879c00b4e7023164a358eaee435064c0f381754f6b3b7800bdb6bfdf61c9b54b99e1b8343ebcacc748d5ed8660}
\pessHexLine{8c25af018f9d76c0c404db02a0de0e66f7899a54e8f3856f66981b81393310c1c0ba8a72a6e70ee26bd48a49a153514c9221cde1f188efb0c1f0d8c1b9d21538cedb9713fb910380475066860f5da2c85518fcc1db05ee3ba6977e49021fb09aaed5e0aea0070eaa219a3b607ab95c58821762dc066072aa41aa114f7440c4119a4be24c62f3ca6a4faa6406a7e7e070736c38b20cc870f657ece9a603c34400}
\pessHexLine{bbad35f635d1b1910756d4bc23c0752c35b0b8d0201ed0daf397df8a808b85fd61c723dcec90b9926994758ade1c7eec3cc7e533313bb343a6ce63f4407fce6c59485e8c2d9171d981bfb68c148fa2f814152fad138817a7c7968799ce3235754df03ad1d1e8f31adb78bacfa44de074549c7904ae3886f00461c2421d531f0053d57c54415004134a22420efd2570c2c0b7e8ad09741bb4ab2a6456b21ab429}
\pessHexLine{bd2e3f40adbcde2cfda4a3646bea05ebed5e007b7b3d02ac8386330d7bda20e066c42c591fc9c1da0b593e9904453c9d55e7cfbf163ea0d1f2a489527d04a6399d97359a6f1205665f2bc331c5c8b7c5b8f10e9d18d7b3e56a014860a0c0c467de6a02811c0af031c08763873554d62c2a562b9d9590a187952ec4271f7f6ad47e46cf8ec5d38140e8506cb89f20b105d8ad4e54aa3061c26c2dc1fac768ee5b}
\pessHexLine{86e7776585e77828a71fb72fa1dcbb2bf6c4a178f38a0efd8e43e377eca80b6a68cac4acfb50ec812386958f4103847f0b060e076d8f3995595d86459c571f80e683465dc314ea1a0b17db4f22c6c6be2af9ca8230b8c6bd51cf1adad0788d6a1e878a1666753a56d4689fc40bdb7e90784d22ea1cb343b6584d572c1ec80f0c1fd6a945a8cab293d731ccc002037e8a830ef1fe2c91c5146ded00a9440b252a}
\pessHexLine{618216c17fc8f06d183cb0a995d90e02796c047213e6fdc366f4434e79c6ad8f2120e40b0edcad06da0677409bec116f5ed1fe16b6c56bc3f637afecde92ca935ccfd107f0cf6493f9937e592803068cbe7ccdf299284c1d4e8e9d7b98479feb4ca5391c87172ff665f7d8d19c957b2ebc9ae202e6b46dabd33fd5da64d3365fe99a7f913d20b0efd0790b656e8d80248b29bbbfd23937adf354e634cb18d363}
\pessHexLine{6f7309ce34c98b4677a6b9bdbea1713d18782bba6aa879d7e6b44bd34aa39a7ad3f88609c1376bf9b855ee2e576df302e91acd15c60d6002755fb000bf6e15bdd36130dbbdc6c902f702de1c9ca9427b4d4601ce155fb857ada99483d7dfd34502b28ff205f49d9a86f9de0a27585b801ebfafa96fb19ee9817b93c7b761cd555e6cdae34340264cea08dd103a15d0e3c4949552603c5b2f188d63b94c4a572e}
\pessHexLine{151d8dbcbae450d3f0a45cd868ba2e4c9b415f2a50ced5cca1c35efdc403033c09d33f66f43efafd1be8bded05fb106d388a39b418b72de8727d0e8edb5c394f6b091954a5d4c8430f8167d6a414e86ba8df0cbe1f8209f88cbac893ba14899e37b1e0635a81bd35962c85200fe45b6360e023b45025828acb99392fc478e1760e7a456c96fd8442eec69f439374b53107dfdebc6a7a0211a6185dcfbf29eafc}
\pessHexLine{ffba0b5461a3aeeeb89985db0f2267d419d81d50e45deb4edca2e32d9fafaec51b1b0f7771a68b9499d95b9bd9353353ad293d6f13d89fa83f6283f1e16a4db029fe1faec67e670f2ac365517fffe2a693932ee375a106872ca1c871aa6a74d50877c37eeb2c04788fa96c736ddc37149f4b2cf74bf6f84381a5073e712e4c5add5f50d0d450942790a994d853c4f619b2a02d3258489b93e846883d7d3d1b1a}
\pessHexLine{726410d9449b2681eaf498da5693fab29cdf421fd6ca2fac7813baa2edcdba5cc932a881299f412c8077c330932bdf6056e3574e1b4cb1c9f1db0b1750675b57f31d353169de5e7274fb031d9b7c5b03b4cd90cb9878d1259d359bb679e4b3689a227bde94dbfeba015c70e5d839dcc136d2295eb25f2677aa876cbeb8b37a4d334b192933c847e33a87566c266c24d7b95de934d6f11b327347dedf95724869}
\pessHexLine{8a19aed9086f46fb434b8b8b798be4bb68287e6cc0bcbb08b1bebcd0b987b25ea35046744dc8758bf4a6300d38fdb65139d85ca61acdb14da7bb43b1773c58a16cfddd565d6da97efee25b73ba5b32939de0d42d2ee17806386e20bf958a7b7d6c4bfbdb04ef1d274de7823e1a7178dcf4aae26ef7bbeb0e407fe2897119fcf9cf0dfee4e7ba4bf33b380cfba58ae39368c27c24222122cc6d6bb12052679b57}
\pessHexLine{180c82a65777394b987c4505b2e9c2822c326d586298d64e4118a392944d72434b0719e6c622eadcda0d6d6ba62988b9a30169271853f3d10e7e31566786a0499d98c20422a386f5102fdbfe8b3706cf13cef00b52b9146325884f0041d795789ae939b2663e8ba1d4765a34859ac6584f515eddd7388148421e6bb563d4cd53bb85a31b7d9c4e855110e4cb3d259351790241cd87936df2eaf828e420ecfec8}
\pessHexLine{6953bf4f1e842b9cce56c04da44d8e63d523349510672736a9013d70521c3d8147e73dd773ebb2517d2ccd01f8d95508c3962501643dea2490631033fc87d98fd164a47d94287baa7b596b39cf5916ba72d03c1db61f6a91a2ddafc76515577545fdb6595379355fefb00e2e639544dcb173fb7bde93edc77eb4056cba4bc27982e63314758e85152e9e48ea9a3e81cce1e5dffc5b478327d4d529f05080b741}
\pessHexLine{bb188356c1ee59153b6a64eccf8e6c5feae86d0a268cd1fe9edb253b42ad833f44fdf07df41535840e1b98d37ab5f4b0b872825f500c86f88bb2333118cee118bbd73ae982f35aa79b6f35847a7af40913dd01b6f09103b708df35c56ebb8362832972ead3a1bb5df9b893eaae25f294b8b4246a5de1ea56d7b18d806c0504d6cc0448a34f88778403fbadec86b3868eedacec33df4e003e9e93a03b0ecfea03}
\pessHexLine{a8d7c06675bc122f2d0171fe9954ddda21e22c9c3229fc698543172ee673ac0b84873c426c335da44156a71d45a292dfe40c7d4206847b5d57e3261062d72f30d29ea7b208ff563ff0ff1f504b030414000000080000002100ceccb0c1200e00008d2c000020000000416e616c797369732f515241434d447261774f63637570616e63792e6c65616ea55adb6edcc619bee7534cd18becdaab95a53841a35809}
\pessHexLine{14494603c7881ae9cac68618726745065c924b7257515c0349d00676af7a482f8b144581a640ef7b93ab3c80f30efb24fdfe39903324772da5296af130f3cf7ffcfe03379ee75951b15fc765951571c893f107715145537eedc5ead5d9e9f9f9f844a4a5384a2eb1a68ae6173c179eb7bbf30bef97ece3305ce63c0daf5936635524582172c12b316521cf7331dd29052fc2884d0b7e55b238651f89f99cb3b7}
\pessHexLine{c66f7ade059657a0c5127e45fb0a518ab4a2555310c13f6925c95571156769c9783ac5bb30594e45c9663c4e708aa43bf64e20005e55ec2aae5251965810f29465e0ae60557629c05ac178586465c98a6c994ecb110b9615b17c4d4bd3ac6281a05b2f5b5661361746a092e35a6e1933701c1792aa92199c4269505d494b0b31cb0ac122be125e9aa5795682f1956061b6e2458c0d62ecedec7a5e0a8a65ce43}
\pessHexLine{a194fb9b4f8e8e1f9f400ecfcb20362b43fc99b20fe2cb8f735148eaea85b4c207b1bea8cdf111b4d73550ebd1399fe7499c5e7ac419c4cb97150f1248274252aee74916e9c9b32376c02eae73f19c3d7d18a715aed8d1843d3d11613ca515a70bdc93fd77d87196242020f5343526d0fa2b49819ccde234ae84b4138e97f61e3368612a662c0b4a51ac20eb017b96e29ff5effefa9cadbff93393021cb154de}
\pessHexLine{80895254ecc863ecb7ecde88f9ecf03db67ef17b79efb3bb6c6fc4067c045729ab21bda3f5f05cce06f501f21df43b8fabb62458eee545bc82d3921cb0e09ccd7959faa4a5840d7230462a3e1ab2c129ae8f24536745960fd90178602c1fd37a36982d531c0a067efc0f3b651cbcb03db6635e63ef2196bb66f9447ca60c306e8e147372fc9c9dde925ff1794eb6d8ca7043ebac805a4e27ae08a760391f1b42}
\pessHexLine{b53cf18ce4a1d35248249252b07b10fe9005d7d8bd4c675932a5231511ba207d034f8003581066e965c1f670058ae273580697c1b51f728ad388834722ffe0ddf75809d4614f233eb9a5eccb143af4f974eac36311e92d253cbc99dd888bf58befb11cc6bbbbe9fdbfd4fbc34669f5d287b552c204f704a837515071c59eaebff963ad7a1264c4da4f26af57e5a9a5cae62949ffd055f0e9088fa1e45e659608}
\pessHexLine{d4445459eaaa91ec74d4d6dd8fff8522b436ae447c1951dc1925a8c38cdca396e0ea5ec9775b7b27c2cf52f19ae06c0cb47ef94f38ae61aba36e68b5acd81e2918492bb96edeccb334c353385591495ddb767dad0b13449e7ece114b7991053c8893b8ba8620bc6262258a6b898a6c1ecb7c55c96c58205501942b89914664becae269e9131157e4922cabe111b71a438d8d0604b6b43467e9d0f2e58a7c1919}
\pessHexLine{f3b30c72592009f42c6149b917bb2dec2233af5fbcc0eb21fb14b06c3489fcb794f08567c8bc9184e42f047475f89e26a3d46101d48869b6462c5f16a27e6ad8984822e5320c41348e1a4a64b60e1d7de3d3fa49ffc20983bee348bfa4eccc2260c4bcf1e896a66cfc23776d58a0ff00863dba1b48a5a4948d864d368242dba8796891daa6e23b6c10cf24debcec1231fa57ffb97ec81599fa2de82a1b185e47}
\pessHexLine{da65c6532d86af1226826a06ad46dc0e4c151b9336357e0b7213b62444694c40047c329234836db526ee96893a194e925d75ac4bd16be7bc5cab0faa1a8eacec8d183431a4abcb9e20d25e70abe8514ab62347e57a6d5183846eb428d78be8de8ee89c3de3cf596af0324b01404fdb3aad31d92f8874adf4b99837efa4a7479167858054c3a885ebcd3a94849c0a118555ed2abaae7463381747699b8a4b4e25}
\pessHexLine{2d380cb3a21089acf451f5a236076a16f15c56bc9e2efa120a7255b1930370dd13b0c592a7d572ce746f40c84195222a7a0082a91f1d04acadc76337b93fe32c20fb3d67838807cafd5ffe9d05ffa73d659a0f3a46461e31e8783befb873936dddf35ccfe181dc70d0868cc133846cf0dcce05ad847cb7b9092cf0b01cb2b78aca9bfcae2e82a1b54fe2fc815325852446483ba40243b905ffdc73104b6d4f33}
\pessHexLine{36080d00a3621e74f6610f11a51440c2c3c2e3bd71793d9f8fab82a31f8cc6fb4327cbdca4d218d1c90a4b24049114234632ab2b375236470ed338e8842b45a342bf4d01aaa05052506a08b2aa1711a4455f030a1a685d44d80c19da81940c746ee359f2701d28ccb8e441d38769a77ed917222f5d1cac5345e3d864dd9e08fbbeebf1766ad3156e256f8429a3727a866eddcf0ae90b1aecb4080ef877e5cc37}
\pessHexLine{baba13985b43794bbcd6e79400b70378bdaa3b911636c4e2704b30ea1237df1ae68d1fdbb655fe59637bcdd59c2709b66fe78878eea4b13bad470ee7a93949bb2925ef344b912c9a63cc038292f6b36038692c945d11654afa5080fa33abd65f7fa994aa65484d8ac34958a3a4c6857e6ce7fa9193f9f54ab6fec33fbc2ee34462a45c067f725dc1d3984a61078c9c2ee701dc259b35f38e66e4240754554943}
\pessHexLine{952c9deecc33d9c9076a76646533bdc3570b4ab71c39776bfa0b93c5063f7d252fffa68c3e88b429f0ecc597da4fcf4736ea1fb29fbe32d90f40c056a4d9ba4aa1779fb28bfaedab1fe8f5e07c1cf262aa4f82dd57ede479e116c832122292fadc692508f6411220d14d7d372401f6f6953f8210aee1a88a49e977db2452bed454f803ab323e1f3638e7b07483126f65797dd7d1a25af3d4fd6185401d24d8fa}
\pessHexLine{bbefdff747ec7d7ffdddbf3d5941d3565de892d82a1ba1a70c355f3e8e5abff813f36babca8335c0230e7c3507286609a4b436f98abf9e9ca13751419d96143662414536284f7a79f24b146985e8618dec41ccd5bcd14d606e06aa6b0117aa6759d53dcb5d5c4b83bacd8b6ab82d2e11f6f853bfd7ad37547acb2d0102b9af4552452278707a9a65803e2fb07a334b85086bbf14c96c442ec56583b4fee62f85}
\pessHexLine{40ef2b3eacc4c4daa5d214f8a1cc92cd34c2a9048c767d61206f35ec76541a83cc11b8201164da46155d097fc6a1ca91ecafd58488e0b1baca745561b1c1dc823997625f6c7214db47886f42b6220e26efb2424e8c374d66081c3f5443f2b9e068d64b42d74470a872962d0bf4f4707ff2a34a4126c894cb62850ea154e3027b2cd26ca599790a2346a5839a9a904f67f9f64e073e9fd45320096003420c1b35}
\pessHexLine{e5fd7d8d2a840c92f58366ecf944029759aea0dc7edf8c039fe04f1f44d51dc75b064677d93b725167a2885dbb9a9b27941bfbc6870acc5efd9067a52c2a1ed428d84df1a190d54c2fbb03e27747f26773dd84630b81369150620e76f6911d88d81dc5fa5dad82768037234bf59f35b8d40d7de3bb1b8ead15ed1e6b99cc1cde3adb9929a890e9bfb3e70dbd930fdf51972ab9c8731024961128271dd3927724}
\pessHexLine{9392a35db6f7766d9f636dc1634d67aa02f01864f4e72238b4550cc921533da63ad65321d2c703e33b126691ffb4ab19b895659c63714b37eec4c826e7d923238d485cc14f552c813ea42984f5c4e9e5ca050dd1de5442838a3a4fb280073bca41140b4d7b003424e05e507137802e1a050ce5bdd1eb7038de771f681ab5f2f47da79c2b17932df26838258108520d1505e10d54fb4dabc6a7ad7eb7f6ce07b5}
\pessHexLine{e024f47d19f08dba55c21ad0499098fec4b3994a0ab2b23d46f191f7675a27401b85cb52cd99526b6f199ade5821417f2458dede9aa4a9fad8b39320b7aa7af455f3ba8775f8f4bb0edd98c3ee0814908d1301075806fa29c42fe88d6c0488d532421fb049c587eea7b63686baed23dfd03e2642b68f3d0d239f760663d40298995888729ebe7822c146f45967566494b2d150ceb262ce92ec0a002c6b7e288e}
\pessHexLine{09ae3f7ebf517aaa3c945f91592e8a1df9519999a21197f2332a12ce94be5517f47136e7057dfbc88224a6c91b6ce6a4449166cbcbc86fa6d0376d24166e5294adc542aa908a687ab0fe9a9ee185ec61e9d9a26e6917744bf43451d9282cf4ca5b7527dda4dc694006ee21bbc8039b13ecb68ade14fd3738a076a8dec6c69dca91aabea467d1c2c4de4f5fd56f2fa46abb7ab29fd012193c97325736f04fb320}
\pessHexLine{bc39834c85f95dc6b8fef581af5c0dbb350fda6a560344b8d03e7d9792c55df7a133d97439eb592ebbca36b84de315811bfd01b86dc274eb1ea8de3b3d209535f3808827b31e11f63b4adc245887d1ad4c6e62ca1e69486cbad7c3405bde36be5d58730e85220737f346cb389de5edee776872ac956d9a468486298837d2aa76d681f412e3b9e472c38ea90cd7665e019db6471839a2e442faa20a70cfa467a9}
\pessHexLine{3fe0aa5e587f621d6c2ce77df93f02853a9791b28686c478afbedad7e9aea62ac1dcf9680b44af3a785eff08e98dd246f2ac707fc9328b0bf423229dcad44a731d945a71aa16a91f1e119647d7798647a5fe48426f2fb36cba136069197f216a6c27d047dd59501a51194294f4339cb88cc4d40baef53760fa150e6d015745657e405556222fd56f92b8cc64d9cc4905739e2ecbb088f3ca37b66924bb495e90}
\pessHexLine{4ef3ec8c3d668fd8ab6f999936d1879533393424873f23e47fac8bd8c774f348df3c3258dece0b8fe446b9562ae380a82356dfbe4f2f55c1a4bcbaeeb95005d1bafbf7de791b6bce64e578078cb543eed5b74e027b44647f65ef186e4b693f678cf6f3328ec33231d9966c78d36473d6348167dd1e90da8f1399310ce17ae389de75e2d66927edc683482c684dadcc9366ac6d55002e99457fffb270ea0a6be4}
\pessHexLine{606acac5889da80a1c7acbc2bab4b412e862439d6101bb05344f17cda71d59da8234a1bd22df93afe4af48fa7380d6f87ee3fc4d17b5a9b83ddb54db9e0d2716d1c7640ee5cf274e7d5f9bc5eb16e06095d0dc28a917dfd5a089988e1e838ffeef0009cdd87bbc72efdefe7d69f01b1762c47bddb250f3ee86f6c63d6d791746de592c92a94f0fbdd670c06a33b6492e216643fa72cacc2dd2ffbc92c1355da7}
\pessHexLine{15254c6b7e60346857ee75fe5ca8b0d170152d64041890b29322ac38bc71fa738c34d822bc2a7d3b18d16706bbe4ebd8817c8c1495a227f2d3e57c5837a695e721a3d2ffdb3f7ffd1f504b03041400000008000000210068cf462c9b0e0000ff3000001e000000416e616c797369732f515241434d44726177506172746e65722e6c65616eed5a4b8fdcc611bef357749043486376a4956d2196b33656b20c08}
\pessHexLine{eb8dc6de0d2440d8d03d6473488b2f91cddd995504d84e62c8b73c9153a01c0cc40672cfddb9c7ff617e49aaaabbf91a7256ebb50e06627977c97e5457d7e3abaa6e46499e1592eda73c5e955139fdf0a3fd3b87ef15fcecbee755394fbd9515a921b3bb4747d3f7445a8afd789115910c93db516a59d7767e62fd94cd78215351b052f0c20b5994b22c156c91653e2b4419f99560736c0cd8072249387b73fa}
\pessHexLine{ba651d8782499e0b18e265855f32090ddc93158f99c7f35cf83b9a5e56492f4b443901ca5e5cf951ba60018fe20a884f894eae19c80be1471e9748940349ce7c20ee0b1f66e695643cf559550ab5965846a5445a5e28bcc7c2b74ad8290c050a32ca525eac90631c5908c9a314bb4036b0e4ce35cb4a397094734f28d9d4a2b3ac2c17292b3df8e3b3dbd1e27e2e0a2eb3a2541d2444901deb4af3037ed66b39}
\pessHexLine{46d9749b8e7892c7c0718b525b1dec88e4757729bc0a77a0df6f57fe4248e0384b418c20063e8f05e88a766959a7bc88a8e5e943b6cf6eb1e3552e9eb147ef47a98427f6f0a479de87e70f4010bcb85ff8206eec7b4f78918ff3ef3e81fe86daa35f820d24b95cd1a8fa058680d1ecb08f48a44c70b217d40d70274841d122cd0a411aae45ce40e4be0858891210f77042c96c543270bccfd65ffc89ddcf69cf}
\pessHexLine{0f1d6673df07d3403ddf62c07b2924b375f7bee3348d0fd9ad3d8bb17af8741efd2ac5514105d6caf6de814ec6122ed108a133f5c9aed819089cba7ec352b4f4bd77d8faf9ef754b09a6ca96d8f674f90cac2189e4b834bbd21b171ac8c8024b04b9241d19b809348cc9e1e956393c237e9f66d067da9e01cbf0faf019b3436ccf605bcf1bf1806443ec6f8b624fef17a44af49634a5a3261ad762658fcd5728}
\pessHexLine{f53c8f579aad296cc3d5c29f267901dd620958c0d62fbece262c849ff98a950046602630eb51b89cb4a796e014b190597ab27ef18d32b0bb6859a0a81457f5591015a56422f5f30cc4cf424ee01005812804bc6bf6d0d3ab224550888073d0bca84deffd68297c8d74607b8fc50a4545225fffee2b674c0b2415db3032629136aed4520491d8474b9d1559aeacf408f67a2ffde47e4a6c317bfdc51fdb548f7a}
\pessHexLine{24d7cfff093f9f6a1dd62327c4cffaf96f4153abc9a02a692ab528b632c774adb08b0890a2bffc876a61280bb078fabbb2485a1a913f02f83d05a4b8a4b894fdb41c159d1a073b8d90ec87ec3f7fc31e928e22c71db51fbb50ebce0a018c80fa71796d2f551a9d323b573d476a21ec566b3a8e321f8c2aa5c7536d11602d29f8a014458ae1298be3a84426e62240ac2a256c17ad06a38597856454960a5f53a2}
\pessHexLine{1573099387820f853af6a4e2a9ac12134211074f790cd8204569a12d9a4006c19022d902e0132c1a6995105d3a71abb659ad85fd00d6c6e07409bb1d5282524e5a252aa2014f29c05b4acfb780da5f513d18c9ec9e8eb49214928ecb7eda085643ac86d37384d31ce23d11574d8ed5c25fe20c108005882f3de3c31568936a997a2c881e47c35e506cf11d78b535384f3d5ef8686e839bd5612157dc90c6e811}
\pessHexLine{c3064756ed004d312a8f805307d7715427c614e373816382c3cb80bede929bf0e2f115d0e782c83882438a4a18444b9ad6c6c15ab6cd1a48c34c49318c0c28dcde12219cb61dec91864d746945f6f5f36f9a351da5aff5975f6974423109ff4e5601b6b7d43266185bd969abd2042f349f07f836c2100c09f9a96061947ea2c0b98fdd0f0630db506708354506980af176c542f85f59ad0a8aa888e92ed9aa09}
\pessHexLine{80044d1039618233bd31d2b5c22ea2e4f1d823820f94e0f698fd601a257c2194f6542bb06308e1bb4b03dc2c0092b815dc9b332d574942a45c143ffc6e36d18bf14423162efed5fd6a9b1c64a51bb239a5854dd82f8218423a126d6f0919a12d6dce0b3304ba14673f50da18985f8b24db980f8905c445cc2f42fc9b0af80576a28990e86f801fd7d43501a56d03997b9b491a1995660ec877a6e9684560a41e}
\pessHexLine{dd9c47c566d4da6aa6e06c9a2a63188fdb4640d35da7e610f6459aa3bd0d290b270551ace454e811850820fb47296d909eb0775dccbdd4c056a6d67539255565f204832e82f989a17fc61eadbff88311c2a4964c3d20880d686ecb9c3771b38980b0608519c22b8e834fcf893a463fcca6f1eddb7f31fb1cfc16f3a6733022933961db9e7ebae1d450b719bb7b716c383639d333112d42598749a07dbd764a2f}
\pessHexLine{e6650915720ccf551a64b1bf2921c20744b4d01b06ef8ba235d9ae8ec9cac04f292ab709693534e468164882fe004c79ade9294a9fa892ecd46e3478846fb3b29a432674feb681c773c281d3e90df8b70b46a49e6e18f324e37ca4b30972f1938d5442f90284785749d33d1745d642e6cc40879254365412d23a5c9a915a38dc2c0173439e2ec405d90a4e30495043ac8d58e0502efa9586a8b6738927e45f2e}
\pessHexLine{d4391db86b69c5004ea38f36e218b8f06a3441610b59030a182d2cadc95e2cff818c079c1513eea32a08222fc262cca7d4182835e51b2a1f338bc742a7d8298ca8287103f57b9e10ba2acf8b6ccee7511c017110572c7829e9340a12ec02d10c53e32de080b4ca1f4382b51d7f4cfa05afd7d92f1aa4c012ded78d6dd0d0e34b21704a8b3492fbbbc3ae75d6c040bf3d15ab516cb7a1f006cdd312d616b30de5}
\pessHexLine{b647bb61f0eb2468c3d1b847e90220542eeab65927255eb28eb9b0926903c765ea98e6bfab5734cd7f57af6d9c1f2a8a80548ac405a6d9a3d09b90e88c979e5ca9025418a8eaa9973279ab91ce607111740b0503b5e8535359f0140c07a21661a49b643ee4c1004dddba6ec0d91b3723e8208c083da7b5053f4b5ed267bba6d0e291561f67b2b56148e0c7f6dce629e6c50271ae616a60fdd7bac0d5aa1b7aeb}
\pessHexLine{db7e748a950384b1f5e79f0e7148a0665f375bef829b43b10fc464992453073de1b74dc9c42fe33daeb2fe3a26b8fa1f30027928e40db8aadea992a03a3a3a0af1c62481c853e1b18c395aa4836c0648136767d00c7b90e68c094f7bf43990b687faece85eea8b5cc02f8c8b44415d46d0647d0902fa01fafaae421f20e5450491363a151b67415262e8bd4c027c4c2b23981cb219fbef5feab31e12da96f31e}
\pessHexLine{74479c4a103c0425e6d0ce788d5e07a6228cd060bc22c207a273ecd0d1bc34fe7eb9e8616790ba14a72065e9d0b65e83cdc0c31bd7dfba09cf33f66b7603fe1e3a23694a3f6d5092bc7c4131224f751eff83d50d5acfb540faab6e2f147492dca135315a998c9655f56aca55c2f3932d29df3d3483fe2de1c424781e98bc72453627dae825d8078e1b0591f0ad267268a35f80bd0349e3b0ed5c10bca34e073f}
\pessHexLine{7ef3daeb373f563787b8fc0e5e4e8a53ba078035d465c24e51d574b5a0f012920505c02d9de0f2228ed053255f88dafd129e56a55744b9fc59c9c0d377308ced78142b301e0ee69fc690ae9a7cbef294b36b43073ddbb5c3994e2d6798671eea97437c39d02f07f8728cd78ce0690714150eebec333a47466d4d9542987df30d1ce8d0c89a1f95639a6950cee2bcbe1bd314ede46ae8779f19c27648cff6416b}
\pessHexLine{a59f773080667ff7991abafe1c47c3146cdc350b6bb3b845f72cbc77cf32923c8d205eed8c58ede1aada99df6cf87bfd6637097d693f1f2cfeaf00cd3895d2cc2e34eb1ef267e854380d7ac66becc61e813d8dddf6b1d91b6a0815b081c3b4e1106f3f1a4b6c83b85e12abc1975af255858bfaf80f2d719695dad6370c529d5be45989911950a99e48095c4bd76fd1cef329057623519d1d99a3098333ae968d}
\pessHexLine{2b4380d1102b19524823b263536ccde84877a6d781ad104bf8db341c50c341d380beb8d77249477911192991fdf6df1bd91a3071c676690b33dc30d8cf828f8d0e0fc73a0ec63a8e3b1d8c70636c2ca9a437febbcf361ac0c17b6dca1f6b0d918dd983d68510811da427895760a3552fb3898e7436f4397e143180c66dcb6cca02a3e5714365762cf1fc5eff6e5bac7a729a16ab7542f503b82a9d5dc93a01c7}
\pessHexLine{91783a85387ed2eaebab4f3635f8362c34d9624e5880a6868ba8f3e526c1579a541f008ca9f29691624785af313b0ab48231cca760de222e05bbee5ca4def9cad575706323c6d430c9e2200c79c22acc3ab499d5d2181aa29772a1ec4dc5a25eb1d91e95bf53b1cc054932cdf496b5509aae2a7661722995fcf396a47b7b6fe390bae3311362a8b0f0eba39143799de7619e652eb37d5d4cd61f7599c429873a}
\pessHexLine{69f31e9cf624a031b694434ed90c06a220305583adc491072b9b4ac8cf589a49b311194625c36b0e21f5a5b8c9bc1413fa70172d11bf3ab3f33ac5ba9d6531b80b9da7b49273cee638043373fc1c21a7702d8b0a73a3704e2df3ba4587f026bae6745ad24dbb39a6dd178c9937f664c285bd545f43a80f7272fafa42afaa4577083b840e1b7c402cd97282a6aac6b48c5365f9cd04fcc20e86bba4ad89fee6c0}
\pessHexLine{a536bc136b3b9109721f2a85ede39769017e7b479ff090780fd16aec363b0eabd228c88ae428ab0a4f981308bb131535e1dd3afbb3fbe7162a1239eac0c2ad4fc26c4ddcd5dac542bb0019ac5f7ccd817dbe7ef14de32731bae395984716cd06fa2b0b579f37c334c3a6a47d9ae32ca7f13755fadfa70f3b1e28c5931990758d76ceadce3ddbe638dc32fccc2760d17f2e845f79e29ea4bb0e70fb45c176fb1f}
\pessHexLine{619555e2aa2ebc6733571d9f305743c7a0b4a04c32bba6af1365e58b9ea0dceebb4b684226845a00fa60c609dd023beaf3a457bbd01c64e29c74a57727c3ec6f3945ed1c3d416c9cf468a99eade5ac0470c64b0cfcc42763a2c40f2da33254c7324d51a9cc52d5b4b000dd4e68540faad8d2e745eab321054c1aa6a8888d6313615b4783ea54a9ae4d2d83a2c27c0afa126527a6040676fe5f80be9a0294e3f1}
\pessHexLine{a5066efdac0b2d7831b59681724d5d99cb85b5aac1c0ef5575ea58844cbc9ad2f30ae5a682eb0ad00da580ed035cabc2bc86630368e47488c6006d78580dabb7083886011759687598e44a172d6ce8530a03ebe24967262c64d51f4a8c9cef8c98b73adb1fb070b06ab065b0605df9283bd566678f4804527965395a74efba56eff2fa7b7cf3626d5c780f5c772fadcdcb6ea544ded87bcfd87569acf311ac1f}
\pessHexLine{d5b0e6a354c23695829883fac124ceade517624401515896487dfce97fa9ff3f504b030414000000080000002100825eb09c260e0000372d00001c000000416e616c797369732f515241434d4472617753686f72742e6c65616eb55acd721bc711bee329e6e6854c4222a5a812ca741568c93e10b46052aaa88a056f0d7607c0d8fba7fd21413ba9721c974bb92529e798f2c587e409e2731e4079073e49ba7b}
\pessHexLine{7a7667170b4a741457592076a767fabfbf9e868eb3342fc53891d155a18bd167a7e38f4e1ee7f2722af33251f9409b0527b25c457a3eaa179e2a198da67a74945649586c5d7696a940cbe8e32a094a9d26c5e859ae976992c6aacc7560a907898c5591c94089e993b3b3868bc120cd54228a003e4271a4974f3395cb32cd0bf3e2b34a2665158fe32cd20b1d483c439c299907ab276b1554f4fdb14a0a358e96}
\pessHexLine{69aecb553cc15db35c5fc8528972a5d25cc5220d43bf7859c95cf945150b6f220ec4f5777f1b8a838180ffbceb577f115f88eb57afc4c71a362b47b94c964a4c7684e7edd3dabf0fc51d58f2bed81b8acfc5fe501c12a5b07bd17bef01fe533f8075621709ee8afbe2e050ccaf8046276145ba121371090cc3a3df89af549e8ac30f4592e6b19f54313d2caa2080457a056ff8b0fc529c338720874f5cfab86e}
\pessHexLine{0796cd785156152b3f9045698974b21c0ceeeeee8ab1a812bd8033049c3157b94817e2933cbd80bf72b29458ea0b55a0da04682b0453e840142b30fd6e5e2562297532a8925247b444a259ca2a544217229239684c2569b55c09384304e00e25986f37cbd3b99c6b587a250ab2dd48ecde1d58db8010611aebaf544892a8a2f0e9443f4a2f8131eff5cf569f8dd9bc153dbd273e10af7f365fafbffd033c81c7}
\pessHexLine{d77ffa4990f7661a14ff60682cbc9af0fa89357aac13b0ee9edd1c97c2f796f1ee988d0a58091be3135a052758e36f779c9ad2eb73a13bc43739d25db0b1758e95bc506235c961bd77cf127d601708b59641e9c76948e685854032bfc22f60b495b1c0412d3c2aa2ed90782a90fcfb5f7c10b0a7706ba288abc88fc09b90e5353edd672e3d38394b0b5dea0b30a1f91ee94462b819ed9add908637c18f74e127}
\pessHexLine{6992a8253c58947c18c8368a944314c80cb8db23665d461bf5593660f74046016bde37149bf2a142ad0680c4036e427de1ebc5e2fadb6fec1b1fe4198ef67b44b13bfbac72f062080f605f54c0cd52ec3d32f1842bc91cc203474299494a5ff8c351094e5008afc7b1c9a5fd39c61a7ad4c498903cc90a8caca1eef8232a7d10e42613887347a8d970483a1d1a33cb2c8bae6a0e2135af5c16e9685ed2561398}
\pessHexLine{09d4e398e93fdfa04b3ac1b24f5adabf85b2ada0bdac83988bb4ca67ae3f15f72864eb78e6303cb099b7d618bb59e370a837857a83bc00ee7693ba9cf3b2542760ce2f9a24837ff645b74d21244f7f8140bf7c43f27065784396a81344c3ed179424985b202202d4d5a4b558749386c7a2c48aebc728ce044bfa3e07e2c4c642a44a41b9601b772d96d68dc1d61c3e6101c8419caf678f1cff6d1399c4bdeee4}
\pessHexLine{edfd8e146ca23c0db7a619726f47b71e94914bb1c1383bee1d50941bfdec2b353d5651f1695a0a59726aad5fd542d54f92dabbd204a2e99c18dd61ba594b5e580935906cd7a752d7676c94d5cfd69d246893d5da2a0c838f63f006bd6c4fd24d1682a8310ad9c8ffe681452ac30e2b9e9312509e75c78e560df1cd66a48c030ee5d075551ccf3a47fb7da50c9d927cac6504cc4ed655dfce0ec69db7f8b08196}
\pessHexLine{b8264b2f29f5d0c7a2a45c4affb0d96d16ac5d88dccbd0f3abbae2f0ae9b75c71c9a62ed7672b213fbbd40a14e1c0897132475b0ce7d22bf350c6e1917c1691b68cf3a5aeaa9f4f52602352259da1e352244c6672836c96e55d9c4de39dadd7811030dc801d59c1f419ecb9189a1e1aa85250e3bcad896bc0da7b5216aa7ff05fdc3f6236ab7be293cd88a9dd87404babd2d6f14ba66aad3820073b34de0e42c}
\pessHexLine{884ccb65aaebc0f421cfa07988952caa1cba3ed31208038ab4e91934346f2104ba693382b29291c86418c243ee600605c08540ed500f25745980cf03a811b1ccbf14b95aeaa284e6412741542195365b85d09f0018c20eb3d5839886c37062c19af87a0c6a7a7695a9df93c425fc25c63371fe29785f9c4133035f3c44af6371fdfd5fc5519a46dc6c387d8ad376782b5c7cfdea8f42ee884c4830529957ea56}
\pessHexLine{fd088aa7c28f4057256c7117c2ff213c358c3fd63138057696e3a18b33ac3c9e59060d32904e1abb62912ff2000e3a2bb169f64c837d24a1c187ad701d2bfd8c74ce24a4697867763dc16f19bf2294268c85c6c912e210f74782bac789c16b593546a613092cd29ec48b8982b67bf3fa3d94fb21217f36cb28907928c6acaa21c35bac611e73ee9b43b8a704c0430899598954e608592f553e263274a3cc595b}
\pessHexLine{c2297d1c235fb009ed66cf2f374aa5d9c5695eeb9a054a64f44f898a43f125b8a57d443a7337d9d6f2b65082df79fbb015cfc18ab282c381733220854d418d6b099f37e0f6c1150114070d802dc0d46e00fbbc1e9a12cc204db7a309ad14da4153b8e0fafb3f8b4605503a5c4db6da63e4065d627f386b635e871e7921819c4d1ef12ab2d8b061cf3cbdfef11f9b4d03edc505a65737b39d0d6ccfc743ce6023}
\pessHexLine{462514a6eb1fffd99c48372579154056121f3cfa704bab32d86c4eb72ee4826b2f039c8c7e6819b739a44e37d44b6f6612c75d5c67214fe98bf0211f631c044d8966765782475835d86b9297c63ce4e1f078e6b4d7eda8247537e188ccbde1fec8b4d9f02f070c61214a794d8e3ac37bac5a8276b68383e14893af90eb46bb94328b518149734c49ef907397bbad6fdfdf727b23169cd0c877c689bcde69d2dc}
\pessHexLine{42bee38ba82608514e638f2a59a451b8c90fbd44f4e693b547799538d6425a7cbe714b3b6a97db1d485959a6c2a7559955e56f15c21c8b21d9f18cf3dfa40f3e8b95678f5e15066637a683eca83a0898f0cf2d6383aa74cf4df0ed6ab5ab74832cf34b895c2397cc39c1a627127092d9550018ca51f65c05aabeb32dd3128092adf7eebd2be4588d3808cec185cdf56f7b3b556c874597c62426aade393692b8}
\pessHexLine{161fe21f5bc0d19eb544af99861b70e9ede05107168d8c9c98dc62c09e6d98744977213713d45e669e03ee9a1bd90e6ea69c373305bd80f77356015a3681935554285057e32ccdcdef9c746609065c564c43c5ddf27c0740b2f2f1fd8c9b2cc639cca6af5e12cac66c390709ec2e4696f9020f46338ed44b7f2181172cf2a6a4cd9d06100f8115dca5cc6d4936b9bc27c2757221231dd2b9733ca7095276e383}
\pessHexLine{ad00765b2dbb63ecc46ae2b455f4252b6ba3592be539ddcb42470000673515f498cd894da57ddeb9b0efb0d5d7933b4bb06ac332801cd018aca4c1064d81eb6d4ec84e930e8d497666459df25ac9f372504336a7bb44b84616a3ab8ae788d778377c8bb7c775ff69aaf7732ed27ca585d26fb1c49b83f690d0db03c7620bad2228e6a46e382a51ef3567e5379df5f6e1ff6e727693af81d108ec409ec2b0d2e9}
\pessHexLine{751792b05d799902d683ad4db686c4ac7208b958ae755cb93339338ca3541caa8571001c977e243380daf5ec123f4ca744c5eb53591ad87e4aa57dd04ee34c4f4d91b385d7dafcd405d5cdfccb6ebadf1954513634135d33a87db246d7ab47b323e8b409d9999147214e87a3bd411392ced183f6dcd2225b9e5b96a4b058265511e43a2bdf2bea0208959eacb64b9a35d708002614d64a0e8545158910a7cd96}
\pessHexLine{66250b8c8e486120e2ce9c8813a54c91a487991991f7cd2c5b213987f8e00d7e7959dc5affbca93811c7e2b4299b532e9b53fc72c25f4ef0cb317f39b643cf23b4706f934c169ea285e1ff13f0f49ae6f9d608b34e31e560316476867eecc0a55fbbab0c612b7977bc6e7873d59dd459b0a6a85d709a6f5c824eb75c824e6ba2e3ee80f5780bc9714d72d22539d94272d2dc15800e8bff576130bd81bbf54692}
\pessHexLine{72326ae7088ed629dda835d16aba967a073abde33dc3ba7e44082670cee9b3357b71229629af9903413be2dab135151a82d3af64eb00a83ceeb87ade3363045b0e6982f5dc9d663a73105ed7374175871a3c9fdc18e41082a93978dc80b896a2dbf1b125e2dc7b97ee50aeb3a7cd97de0ba41a237bedb1f9d1f14dba3872563e3e7ed3a4e53112b6b79fd05d3d55ed5649e8b9b76f5df1e3e20e855b96dc51e5}
\pessHexLine{e71b23beae4e90302a09f15011790fcb473da1dbe2515b7e03b361d7d39923ee1453aa376df13d6d4bcafbe0fd51efbc81878df7da89a8eb74dd69c434e74babffd56f377e19719f1c71eafca08212b6c9381bda383ade414f69dfe46f74c726ab5346ef1bcebec9cfd0a9fad4546f2b7a87193dc69bf5fe546319a4c932776097db009bf102fe2e094b7b90c619541645b08020842df6b22cb152e3c0400e96}
\pessHexLine{691a42875de810da3028f33c6dc01dcc8fa27876613bbd50e5d08bc3313964e766743190addfaf053a0f2a5db600051f3f36a7d71759802ce6940385f8fa85e801172f666da031a131e3d31c38a1778f55a043398fd493975d2062aaf6970aafd55f101cb9feee2770b05cc9b046284f3362f9053c07d113ba228097a643121ebf46440d90a1c43b15fb88c8c716542cf49ac8d62ae45f1e16028fa6c39a9d71}
\pessHexLine{0fd8ea19f8c2148af2eb1f6adcc3fbbc0df6812fcf5053e052c7e4202796bad05fd1b50fecdb60159a241c1b57ac39a1d45d93f175d1837bbf79d8823f4882c7bcfee19d022e6f512588003f6463c8e1481767008c866f87c47ed54877ff21adad3be8b69f352678b601c9c804205807f2932eeeb1ae8decb802f2b4f9b112fdf466236b19b26674f1839d7f1031267afeb953a27cfa2d24a9007ff86827c318}
\pessHexLine{f566564e0c34b72c016fd536dd76ece3ddc86a0753f57a0a8a038e842ca4f35242a600809642024d01a039d34fe4838737c0666bf57a475c01017cacf03351f00fd882e9315a46fb22851db17fa73b9eb4f9b16882d36fd00ca90555b2363f1725e46c7f2b6a9483cd44c787ecad52337417e79494cd32bcc3c6556b93c4566bf72e7e4b960245327cdf12d224518f8f711aaf831dc21b821a421902d8042bc7}
\pessHexLine{9eb41752a203369ddeeb86a8417261fba8e69023bceb180c14a4ffcecf92ff0b504b030414000000080000002100c2ff366390040000ac0b000024000000416e616c797369732f515241434d45726173757265526566696e656d656e742e6c65616e9d56db6e2345107d9faf28f669464abcec4abc44f24a26eb2848b09738d945448ed59e2edb9dcc744fbadb5784b44208c12b12e2715f7880efe04ff22554}
\pessHexLine{5f663226974d8814db535d5d75aacea9b24559296da12759b136c274de1ef5f6bf39c20a99457e84b95aa05e27c9d3ddcfa0bf62b9058d1321b14469414dc0ce10723543ed9e513333d764103a9f0bbb034b6167dea5142be4bb9a71b14a349317a8818d8dd263e420a455dea9505391b30218e71a8da14c8ca3361dd87d9a4856a2a9588ef0a63f1804946f34564c234f548512dece99b4f3b257568598501c}
\pessHexLine{2b54630c9e5ba643c659c9348701329dcffa2bcce7edf39e9c16b81f0ad9b2bd57fac2230969df0bc9d5729f5515f243562cd06c998ed9b820d34b94067bc55469ea4879cc2aaa835e74700d10ea64ad8363915fa0352153cb5ef3d2b6f563f35ba677ac10dcf198482573555673ebe080c1dc959a18b42355f9aa4bb63a2414764cbc1b78f6c5e7eeef3f0e94f52556c4a83b4d924a8b050527da1c69421acb}
\pessHexLine{24f11345f0a5b0ef308754c21e5cfdf47b466f07c4f49a2a4fe39924633781dade5193fee55c2c202503a4cfcf6496c1d5c7bf82379d9279273e58e51e26730923e8be003d29b61eae3efe9d240ba6852ff7fbcb80e107387d85dfa1567039bc3e4d0b9c90aac57466c9ed6b616cc09bf202b8064bf2ae0451388e85b46e1a446ec8ecf94c07fea915cd07c8c0b6afcc0af2e7c5d5af7f3ac74e81726a67946c}
\pessHexLine{a69d5d93dddfad0fae6f9ebe523475955d43ead2f5e28ca4977bddcbec46564a3a4c023152d920fc27eece13d7a10705b871fd40d30c36f79bdd3098f9eaef0ad3b4ef463ca569baaf7efce043da6b48af9dfd11b834af83f8cd42c018bf0d489d8f98f4c42589907931e708440af55fc884b690d258d24761050dcf06f948d7b3568b673c8474416c0dac53bfef4a462a0648978d35a55530814bf8e70f48bd}
\pessHexLine{9c6317ae7efe0dc2500ffc32732567ce2b8ec438cb622c07c129ee970fb081b464e6829e1aaf1d489dde57c6954d13936e765626db716e61366874ba3e10d01aa58d987b5496c4547ce52287c411552bd6127c281fa9c1b2a1d4a1a0ec2614d80b4e9f4c937584a4461a8cb87cd6b5cf2a89ca056ec9ea3e2905fe62ddebbbea6ec56f38f45aa9e3f85ad775adb48b60bca6bb059256fcd233cee67bd334c033}
\pessHexLine{fa4942bb2f3c0677f53ce467dc5577ec1af3106dc2aaf30cd255e7399c6711d264c93d1ca597f4b5b51fd2dfd7a42666ec568ce3b0b840b1e70ed1b74a3715539ae878e2bc4cf86a8a3a09eddbd48c92633e63728a8f667f8b1b6f7e7c41be907b157052e76ce73bb94bee70767616987205dcac96ee536c7aa1e87a09a711f8c850e1f818e07edd0c290afd4228d6e426a7baa7a7d770132f1d5c59ca469f67}
\pessHexLine{6c81d02709d61c859aa1bb2db0d7125b9853aaf63c7ec136e1d2ad0b23b72f1fa4c6b0203731a86b0037a2ac4049c27fea620d6353b65535ca95a6d9b3eeb475a13f8c122b9dc41ed8fb6bb1b94968788fa453336e27d6535637f1b03541ff9337da3a1b8859b7fbc02c1cc62ef8e54d6e3b27f481e9754decc8333eac5dd1ffa0f6fc1f10f243873441c9ddff6dbf73ff05504b030414000000080000002100}
\pessHexLine{992a8384dc040000b90e000022000000416e616c797369732f515241434d457865637574696f6e4275646765742e6c65616eb557516fdb36107ed7afb83d45421c75f1a30b0f48b2067958d73559b187201068898a88c8944b5271d320c0300c43d7f569401f87be0cd8f6b7fc4bf691b464cb891d34d9da06158fc7e3dd77dfdd31623ca994a1ef9e9d9cc447572325b28392692d52563e7bc3d3da884a06c2}
\pessHexLine{2b3d67a628c528de2bcff948b1f885cab88a0fcbaa52f1b190e741f064e70b3aa8a0ad853d48aa2eb9a6bc52c424f1c61e4d8b4a739a564a9b9d098c424f4a182023c61caa5990364e90369562e79c74c114f6487156ee5cb2b2e6198deaec9c9b985ed64c9a7a6c2d5ee8094b39094d9a4f986286c7b4f324906cccfd8e8bf4e5f1dec1f336be7d6726a8265c92c7a0dda2afb9d47c5fcc3f1079a58429c6df}
\pessHexLine{b029b5401d00804c48dca50359c91400d4868d4a38cd5307a033ddea07c12553c2295cefd13e0de8fbab09bfa1d343210dbe68ef6cf1bd7f16643ca7436134851cba0bdff6220a0d24b39fffc0d7c86ad8c5c7880643e2f10f4063bfaa65468666effe82e4c422e0454e7bf6e1bd997df86df6d3fb20a8c6c2743c10323005af141f5395272e4dd72bf7dfd0f5fc7e7c2deebf09087fc2c2aedefd48a2472537}
\pessHexLine{540f863caeb5cda5784a611ddb6c0dacefb35ffff41ed631035e97c0db6808bd8f90435971c384e4d9314f01b66ecf2156779bc3872352efc610c2d9a7bff35a92187e05574414eff6e64b6c78491fb26f99894b9ee496c5d488fbb34fffe0df66543e0b1298b6f22fbdcf0e9b8ecb9009c8787c242ce3af9ab8fe3fe45a908a7817390a8bb8ef510a4757a855d84bc65596a44c1b6a36fb70310c5b67a275c6}
\pessHexLine{c305b3069690516c149320b045db419d80fc85891cc80da0e34a5677036ab61698d2686b8169074660c8203036ba2d2c522c46168dad55966c3923c30e452c0a8d9facd77a10bbb69138dfe0322048bb61cca9c3a2fb09a338fa40f6399cb9832606ddb56592afb41aeb573625115debc6525858f10a5bac81d710dfc1973960eb19a33b2882054d3ca76754e3b4de06b3e7e547a32ba8b2c9a4bc6abac75340}
\pessHexLine{615445021b05bbe47464f55c11b9900ab793164c825a21dc006cf215e6c412dfa24e3089a3f898bde984b3acdf8dd2eb87a13fb112256da6f5c7a8bd155eaa299d3ac09d3fc9dc53d74b6cbd242ccb160b5c778633aea42ce3b0696983ff08293a42c541c3d6c36b2cfa8b65983655e3b5130089f122f979a2c439da89852d02f0f6547fad6ec9731470d8bae3c594345c2fea28ba9fbb1e91475277a9057ae2}
\pessHexLine{ca66602dd3d60a43b9ccba9671732fe4a3d8062f56b8763bf5b8e20eaaddcb2cb9fd081679f50e893abc01531e9e6419453dcfae65fa49c7b87ea70b8fc49d2d2acc21d9a3d92fbf2fc9f7239b7fbdf90db0ca820bff2e603d9fd51cad13266e53048ba6d1dd6a3dcec9dc76c36d1d7567fea2735ba564dabe8238e594e0afedf4a16dfb0c6dff02b7c7bb51cf595f39ea1f8ccdb1d08d80626d351670045b2a}
\pessHexLine{2f31279d395a5ce3cebacbd6250fc370717c4d3d2e3d0abb73a54ab9d6fc9eb41dd72e61a19a37bca6f41e9ec0d0252f4e2b6d96078c1b23ead6f0e8e47675923411e4343fb892db0796b87d3e31ff1cc6989ea224755d9af5d5dfcc9cebf6179017133d182ee2ecad16f570eeefcdbad97477d370382c0fa40d8d83d47f3486dcc24e97b75c55eb66d2912d0fcbd45e771a6d9e32be063674a034b2a32adddc}
\pessHexLine{c150049efa7856d89f0dbfadfd0b504b0304140000000800000021008c0810160f080000511900001e000000416e616c797369732f515241434d46617241646170746976652e6c65616ebd59cd8edbc811bef3292a373291b9b617b94c2223b2c78616de78bdf6043bc06020b4a8a6d859aa497737359af5fab2592c906b8020cf9153eec93d0fe1274955379b6c4a94ac00c90ee019b27faaaabffaeaa769b1}
\pessHexLine{a92b6560265979af854ebf7e337bf6fb174cbdcd0abe6a4afe4da5be8da2cf1efc02ae0a0e75818b325642ce14a846c29d300508a3e1aea84a0e6cc56a23b61c0aa14da5ee5398816eb28c6b9d37656494c0bd38536b5856ed4ec58dba87b2aa6a6072057ccbe99519aec0b0750a0f3e8b24db705db38cc3ebe76fdf7636ce5a6d5154d55cc298e9dde09ba65f7045660c66bf44730321cf2a99a159dc2e9cbb}
\pessHexLine{a3c025979a3f15d23dccca75a5f0f09b2fd9dddec815abb91346d6be565595a7972233a2920ce5e0c0922d45896245869a8caa4af8ba61d2349b3f4891576af3b62a118528d2dc2caa9a36c286ede69c29b3e40c317bfceb87f4b3b7e00dcf2e798db07e8ed35124f114d5a66e0c5ba26b34b716445159910385d486494434ae9520bbefe1620a8f1e2690954c5b273f7fd7b09226e27fff1d2ee0eabee609fe}
\pessHexLine{bde4995891c8e7ef8026a6f0ccef480dae19ce4711cadfa237c114bc527c8386d68b5a557f74f6c0fb39bc84eb56fe07b87921244981f96dfffc3278bebe8d007f6e4235341fbe5fdfe2b15024f9269ec3bffe06d74902718e4373f8f8d35fe0251ec48a4163eca2f66f8d8b90283b983ea1e5bbf4d164973e4e70337a6d956ab99a762bfd0821b0bc4769acae4b62eedd82bf5b54f982ef6a3c234e08f231ac}
\pessHexLine{f1498b4d0d95c46537072c4a0918b7e7f6086a8de2f07e064f0fd19a05083ddd4363b6f78ef3f10e45cc5a48661692a7fb9090367ad825904ffd0b8192fc1f4e3c210587a75ff11c962593df6af263cfc1f815fefaf8e35f136b3a051cc45fb9389827f00af57e0f0fad1313fb2c7ff5c8be6148f0492b700e32a1ccf6005e725e03675981b98851f200660cdfd4660225675b21d7e4069cdc3021579897aadc}
\pessHexLine{0ed4cdb21459c44a0a29ab9c36dde37131ae98f452a06036cb354a9268ca991213a2cd6c74409b007d96c170f844305cefb9733e427eaf390c81161f8a04e7e8218876e10192838d3dac1d1de26442980e50f6044288e4574bcdd5b64714e2c169fda84c126b12b8f8abadb3625d6d10e4f4114621fd7e9caeb9b98438f05f8213189e51e4c3c44a5f6c985a0bac683f0f9a3d8ec3001a3de9ab2095d80561fa}
\pessHexLine{f18bfc0a72808f35645ee332e62b5b752de2df710cb3e913abd60563dc250af28d253c5a1758dbc94e8d6252075bfb38bee3625d183787fee03b033bfb9231cd35a6c7dffee6898bec9b9609137f16f7f08d15706b6da4fa0f1244e10d2d393a9c64e2d1c6d9d02dcb698d6304a5ee1ef703a6cac472c6538678314297f61065d6b26d01d3d374253b9341aadf2b5f0bc8035924e3b443fd8c05a01fbe707b7b}
\pessHexLine{e68606fc770ace60952485ad54c4a3926b35536b07c1c99d09ba31b066d1b1d3fd9ce2d10197f6f9a4f2328ab60c5b2e6a57de4b17541f30fcf009c3153944798a022d8a7e77e31b9885c2662f13b8e716c2b2d1da8e1b058ec414bd576c0d2c71d26cf0c7b3f6800c4c5fd5ba06089f97f70b67a3e19a442c59494a5757f41ad7625bb59be395fd3ba580c37dfffc87e52fc59eef315b9653df99967cb5c63a}
\pessHexLine{823b9ce08f7ffe1304b6f4de790fa67a81fc47dbdaf9674525329e6e38d3187a2bbbbfc353c86dbb9a82a670d9d860612b7ccef03fdf43aa0beafca91ba7752f58a979ca4bb1c128a231129c0c77744a17a0688feaa64b9e9b056af7aa17763a2fbb058a98e0570494f1bd42689b437cc4e4a1c57cc732738edd0766e7257cb02b5a118e0e699563cb2bb6b86ccf85d8969fe7a3eee8436739bb4f786ad1f52a}
\pessHexLine{3f3f9c07b20790ad2bb7e0106c4bdc75959c84d222c70f2f1de785e330867134b20d93bb460e65d8b415ba27a81533a9ef30da64d2a63d91231a67c6b2cdb883b23e16cfce22525b24e115e248cc16fdcd024573c4f4403ade577ba927643a1f16935dd805d98d7d2d1922d5d5bb5e7ad7918c6aef28d6c8bc2a574e3ab5f635de0e5da0d8b4de1578478578af529e01dc31b892b05981139282fa69453aeb8e}
\pessHexLine{5e537cb4b8127efee58c2d978a6fe10d565a81a135c0773abc8e0c388d47fcfce12f5fdbe7a8ebfd0f4438327be9a7c83cec9f4297868ac2e618257e8a18aa577c841a8ad71cebec6ac08ed6eb7b1df8b84da13fe3beffe87affae87a9c34dadb0819313db0c043d00a1ea01412405c5767b447b57c44463dbd29b5b5244f9c9be9a8b0ba369e408ec5ea4d1a8b0cb63ed67aeaec9d07b2a07d9ad6b7349c848}
\pessHexLine{5f4f5fd17c632f45d9675d2173aebe6875ce902c5e2459efae5e88a1a66642bb3efb531be34f9cd29a98b4d7e3e77433460546c8c65d738506cd363576312e5e586ebfd6e19518b536f6f3a028e90ee22eca789de75b5135b80b0b6ad5b13e852fd060f7fd0a37b560e26c56a9151ea7600632970bfc5d99ef78d618aac9636077f7d8f01ce3c1137060fc32db1162702f180647eccdb1ac08bbcf95d0b56dbc}
\pessHexLine{462868759db488e0c35587761c94883012a97079b503837cfcb7d686c13942d841b1f307749ced9241a7c7027c0e95cfbda20680fccfefaadeea89bfb4b638df8e855058c98657b3231c7031332c543eb57dfce187de7f0769d8ca11451b6ef49dbd2b7ddd0777dd7ed40ebf91bb4b043658ed67abfe8b127596fb9110f72292e305a53f4db83ea8214d8044503350231ba916af5bfb53bba0638aba831b1c99}
\pessHexLine{ec337232b60f1d3d1970be91e4b135975cb1527cc70370a696092773aa6b75c7fddd76389e28768c6c1585fbea6cefa85caee8df91ff8bf80f504b030414000000080000002100cf97b379b3060000291600001c000000416e616c797369732f515241434d4661724275646765742e6c65616ed558cd92db4410befb299a9b64bcdaacb3cbc161a19200375321ce6d2bab8cacb1a542d628a351162f45154551}
\pessHexLine{406e1cc2910a07aa801708771e20bc839f849e3f69f4e3e02527529538d2f4efd73fd3ad7453302e604e4492a551703727d9b64ccb6051d0654ab24faa7c29529697c10376153ca4241ba56d8e47040996a3d1f1d13bf0d196c4e91238abf238cdd7c05620120a715a0a928ba33497bf4b0a05e1644305e525a4393c4a28e3740327c16d2ff283113e432978b514152719701a57ca0628aba2c8525a2aa1052b}
\pessHexLine{aa8ca8f7248ff18c175925e5d1a715c9528174011c1d8f4639aa2a0b826a1f7cbc58049f3dbc7b7ffe09e1f7aa784dc56814d31544195b7e0e5e0e33d87dfb93af7f60760e5318430ec77026fd3b9296c20afd651c4ede0312958c47da1ab49fa4794cb9f4f9896279a2d44bf131275725787f7f0faf5f415f098a1a031e8ee5f118755e4a535082df6815574c8981254368554494db04628d394283ca23893c}
\pessHexLine{2024d2a6128140f04688b6c8293f2a29e1cbc438106867528c3724db822103861d52ed4e46f89a62bc8a4ac0b2126cb552ce0813296949a87495f0a5756b0eaf5f68a7be022fc1b733b805efa3633e3ececdd3dc1f01fef19ce8cdb4c7a7e8ba71db87ddf35f6b521bd9196ab8445a79869a90ba862b47164fdb8964b7a70e9e92da4114615752d5f15c9deae8582fc652f6ee87df1455f7480ad2b9926b136b}
\pessHexLine{cac634afa5ed52a590e7328e0734fa320fa22d8acaa880483ee9b40348c8330a898449eb3c438608de8553cd027189050917d1e33bc036744d6a968c296825b5e4b3ea355795af5816eb9777f6cb485294e17a3c35da4f6e26a7605726ce5a8c4a798d8a2d874bf4cc8200b024d952fd0720b4b0d6845e8d81c2ed53220254106634943f3c5d27023c090db6b098fa885e2dea1cff6acbf9155c487212c71325}
\pessHexLine{625365e1926d366847340179846fd0138e9dcc3a92b12bacb259cff4699d672d98955aa968f7dd8f5662475904d3c78a8c7e817579802f19b3c6e8929fb5a0e9c64a1baa4d3c14dd3ac607a29ba4378277ba1f5eec0a03e09e9a5a3b1cd25394abf16cfa0c3262efd4f70ae3f8f4d79f5a69995e5354a63a82db52069b836b450b478ba423c61bce72df143bacd19e3577f8cf7beafa50b4ca4e91b7cacea0e9}
\pessHexLine{5a14da284a80308afa6725f000d151c404efd5ada2c173b60a1d4a1def10927937733cdd437d85cab9eda875a2b9a6b4a0e9b7eebdf699d6efa497e6eec5cadfa753d3f7a2f8269d980e43f9ac25f752a8574a0321ecc771fa060354593b1678ee7de60f08bb7d83a4089b46b54f52c72a9b00fa7a75edda939b3d6d0a429d6ab6e6948da1eda6aa4eea68460330ba45e7ba695ee94b464ab289860c38820c97}
\pessHexLine{a999b84eda4ab5f112b4a1fa69976b2fe8bda4963cddeced10dea83d0c01ae12cb6df05666e395ef4e177b22d3a86aa64d126574a2219ea839d3cc90e8790124cb7070147ac61444d0189b6dc1729a8bd694685fda49b137002b5b7a038f7e9528d3f46da6e7407d45fdacaea813193c2fb16f8e617acb6f463d7d9a37a767f2d44c6a2d395d11ddd94cdd8dadf9dc908fdf5e937b1cfd8bf136ff7551b33cdb}
\pessHexLine{8e9cacf7eaa1c31a77d60c00f5dba686dca1ad993dc20d8bc32529f51012a7cfec3550d26ca5db18e6753d92ca44f4f49ceb6e348efa21d50768ca1b1d66d79a75a0ecb83b0468db30b4c65e5afd2cda03753365c8ad37e072d6c889b88f664fa0fd1a671c3511e58c6fc2bcdaf8ee44d790a183ea172fd8ba3432dae6544f196e653c15895c8038c51d8dc2eee5ef6f2368021f861303e7eee51f28b7a8ca44}
\pessHexLine{c7e042a5bc34593a5c2638aa1f06b7ee5f6ad13371efecaf067e1fce753d0c17927790b601a9a6a349cb35d4cead85d0e42ccfe95adfaa26912426052b717f7e968aad59afefa99d597d52682fca82f20da4422525320ad518712f1675674b7179b6ebb4d3f88c9c3a38ffd31df990b8d8b2f2e6cd814ad4f22917ddbdb733873569f3c2776b140e688476ad2c0d6683177026641e987f6937facefdac67129a}
\pessHexLine{09d288ab579f5225130daf2967e0adaa1c926b38ffc04e0b70915c3f06229435be15764d1b59affebb2c79132e3402fa73d461703600191b16ed11716187c4060ecb623e1ac99e6b437a693e6cecedaf92626c75b837cc62a8e77beed723590398f84eaadb54d6a9ea07d3606a6de38c09d7b056ae2ddc4576e00e688cd3db8e27ef1dec16e96ab5fbe66bf06a49b8e696c114b1f37da5ba6670b66064528d45}
\pessHexLine{7176d26ae859efcaaa8c77cf7f815b28dacc99b2e7ca86855227d69b50399414b88db93789fd9e679fbdfdfd4e21d531c40f0427398e61ddb9cc2490867a44b1190e7d28fd07504b0304140000000800000021004492792795070000a81600001c000000416e616c797369732f515241434d4661724375746f66662e6c65616ea5585f6fdcb8117fd7a7983e45d2aed75e799dec39750bc7ed014573457a09d0}
\pessHexLine{87c05e7025ee8a8844ed9162d6ceddbd1507f4ad28d0c7bedd27cb27e90c45fd5d6decbb7bb057a266869c1f7f339ca1c877852ae15ab2ec410b3dfbfbb7d737df7ccdd4b7467adee9c9efe01a8c149b42e5b01152941c6253169b0de010b02c8332e5c0e2d2e0f303c485d4a53271c913d8300599d0a59e79ef50665d189980d15c5b15fa021997db3205861fe2826f3622165c96b01749996ad8a822b7b285}
\pessHexLine{125b810bf4045a6732e6531032ce4c22e4164ab6d5b04f0b5dd9d490b28f1cbf6bd3d8d346ed32a3677072ea499673bd633187377f7efbb671f7c63ae579c58e4bb08337858c152ff93bb6ce787fe84d913dc822172cfb9362fbfeb77604adbec6055526ff224bbee5eaad05c7285e0ffc953fd48f6fb8ca4dc94a5120f212cd15f90edf6976cde36a38e11b283e72957296bc7a782b3e71f073580b74fb123e}
\pessHexLine{fff3bf41f50397571e20ba08253e42b3362e359f5974a1d242a9f959b408fdbe48ca74fabad0da494da260721e9d9d9d85fbbb28ec8bae4dfc8197376c57cb2e9d9ce7ed94f8c89030b88585e279b3f0555ec802be77ebce9fd9df67d5ca7f043fcdf131fffcaf9ff36701beadf18d0470c0caa18bb86a18c290d742c3f1c6fc15ac1f50538b7c078544b2beef8b4ec731988ea0373d82c12ddadf620c6c95e7}
\pessHexLine{1d785d05c0f7b27194e1d3d7428284cf3ffda7da3d7f879c1748e54b288b9265c026f3df477712bf9438f68e6d810d01007f23942e5f6545fc011894288bf3320c568c0efb8ea81cb0464ee628188568ba46c6064e9c1af941d318917756b20f7cc57648e16495a862077ecded5726d9f272b6b6d3d2026d44d37cb52917dd68ca4272adb6954d375ecd540b634cca43516df2564eede17dc7805bd62db03a91}
\pessHexLine{746550b32b40e6f1739c32b9e50760088991f60f1b178f811958ec017c64d513352cfe2bd44b3adc6ba79cd696a6ada16963e2d639557938253f6888df63ce1d4494dd815515ded542ec808d327c07c7ade0303235a2b0da35590dd9d1a6932f1087fc8aee5e2c433b78b76c984499e79ede70bcdee01407608e2af7959843e3fdfded4b2872be65b5202341398950340a1f135e93302ee649c2fa3bc314af97}
\pessHexLine{711791f8df58392b245f6504c01e225cb78f26ac5ec3e44d611431d9292e461417a38a5c6cd38ee272447139aa58ede2e568ea3edc82f92274ee58f8018fec4d912563daf673ccb2d8f178654dcc2969fbf3c9798866ef83eabfcb0c7546ebcaafdc278975c14a9afc25c80c4f6825707915bf2bac6f9b7db229521f78d41e1f875e9d9f870eeb2f79d55838e2d9c4f9f61c9d724005e8a0f3d4b9fa5b3cadc8}
\pessHexLine{d1784ae7c6819bcd817ae8e5574f71b2d63fe2e3b2f2020f67f73beecf1544cb653b1d28cc2f87ce123f7393113fe9471185f10b7134e1b1487843d2140d019aeb731b49edb8ed745b768f1a71807db10ee9c086c588432e3a0bef3b496794d664d3614c8a47b7b92bb99c44f4bf2fdda6921a4bbfd19910a39aa5fc76582b4a232655d1e53f920468dfdd7c4f0fae17cf1f03cf4dde048d65970bca2f20490a}
\pessHexLine{17c193f45e3acf3ba0aefa185678d4c970f94434e830b85bcc1f737039f4efb85328747e5c74c40f37ff2f8ab48c6f8811e9c26bb240fff06d0b98557bf6a2935ec7b9552f3826f5464fba80d0bc2c49685efc017ff05e45a46361e0e0f71ada936d6bd7da1c25fe2fa3fd4139b2e5186ba51231f8a62e44fcd4d88040c326b04fa16f70d3ed5e9b669b854c8ced95c04c51c368aac2680d387ffb6d2fac433f}
\pessHexLine{c09a61ad7df58776ff7ec066318ec1002a8b143f597fa800a37c46df6eabe2db26036c904fe07a5d50d522b126db65d87196fd46796abb641da73c3119b6c55593aab1cfd39b07dbde26d8327aebaa9c066a959dfe4ef18db8c7ad95b0a6734526a48fc0f1fb94195d0a2a693853716a3bdb1a3d3ca43862b7727d7a5bcbf919535b2a7f2ee6d119e226eb4e82b05c9c7d8527e4f1620f391f849f78c9a85db1}
\pessHexLine{0cf3e5e945d02bf9d6b6e43bbd70afd5ae9c9e474d11b0aa5740a9931aba7ec1b61e166ca651a836be2f6e86e229ee1157b67aa47a6b197699319600427f4d0e1e5d444fb4665c703c74fd91c5054f8d7bbfa5bda93d6fcf844fe85605bf653c26a2aae81ea9fa486cdce1e78baa44b0aa87596c78c20d92f120c7b4ace9f60096277e7781416785d04fae551733ec3ea4d766d1f9f285b3333f92659c8cddec}
\pessHexLine{5aea08c083eac40e3bcecc974167563f5acc27269c2ffb6ba73440f65065faf9a77f0319c1f7a94eb18ef797971465b882abe8ee62014d826b4431b7769f6f9d550b08ccdd5bbb0703c28c96552e85f688375ddb8e376cf867b3d4cdc1fdda09a624ccf09891886927f5dd5af77e8fb2d33e2d324c492c17d9432fcfb86bc13acffcca8b0debea4866eadd7710d73a1793b33815d4d1869d80e867a32a66e875}
\pessHexLine{70fdc2ea2e18caf6941d9aeebebfa1fe1bf3b0a4fb8c55a998d4f047e4d220cb4a68e2757801b461ca1e1c1cebd85f7dfb730050851bddb15e828ff1e653bc2104816521fefb998ec644b84df5f7b615c54a5a178a6e67115619d407801fa1c2ff82d37354b165d575b62da8c5c95fb3fdac5ebcdfc5451969b7862e1a07e38db72dd8b44e7f4098f6ab83cee332a1bfd19bd9ff03504b030414000000080000}
\pessHexLine{002100c32efe264f0e00007632000021000000416e616c797369732f515241434d466172486973746f7279576f726b2e6c65616ed51b4d6fe3c6f5ae5f313d8594b45cdbc95e76e3165ed98b06d934ceda450f0b871893239131455233946d6d92538b20bdb505829e8a5c72687f47ff897f49df7b33c36f4a723639348057d4ccf0cdfbfe54e2659ec9829da43cd9a858795fbc39997d36cbd2408a425cca98}
\pessHexLine{27bf8f5591c9cd28ee3bf98acbf308be063cf953266ffa0f5970339e176b295eaec3852846a3a74f7ec3de081eb222128c07c59a276c29b88223218bf4adacc8581071b9102c4b930d938207116c075924a4488b91125cc28a623cd580e2e5725df0eb44b0405fa7d85ac11b590adb9912ccbee1b1274f47295f0a95f340b0f3b38b8b922643339134ca72913215c047c85ec68bcf732139ec2abd615f215ee1}
\pessHexLine{0be5ca9b75b5fb1a00b25e8e55404aae13f68da50bc2b982de2720bd732af99d86792a52255ec6e6e1245964322ea2e56b7ed75ab9e4b960fa06231a7a1f19722eb36cee9dc641116729873b3e490bb110f2a290eb00996b173e15e5deb99028017c6304e229fc2cc767b6e4f7bf874b8a6bc10bc58e9e1de07fad036f44702af222621fc2f668940299d93237f25422d0406f39908d2b5fa7ec397bf8cb0fdf}
\pessHexLine{3287c3d32b2036650fdffd03d75ce614b076c9178cbbd52b4e7603abd73ce16920c24b016271f2f8362b186705bc13d2e731dc2cdcd1885f5f4b71cb12016c91ecf9317bad9f1c8d111c65d90dbe055c9f65ebd44239379f4504fa17654968be1f7d692e702de8309640d645c141c301fe297dedc06fc2b1efc25a1cae45f9f21bfdfd97c06e94cbf89617828562ce78815ac5be3e417e6e72f12d7c7e7d6959}
\pessHexLine{8ffc26153a6197f405c5a09f4e468c7dc30ea6fe3466c7bfc50d4f24f1f280c5b4e14f0ea7f7d556c01518ebbd7708d2d437de7b472e9c2d9101fbcea458a265fb9a7180c4e90e6e1d2759ba00d763f69151d71bb85f81af626f4fa7667b7a9ee5eb84d4f6aaffc61c9437453568da20626a4cd033472ee3e046b4a50857b2ae2c3edb2a93e382c7c920eefba1313530a63d1e0596953d0dcf4038ca5bb3f6ec}
\pessHexLine{16fcab028c2da3ebaa6a794d3a0068014e09503c430ceb549b75e7ddf42b17f7340c5815067a9306da3d97621edf7ba7d9928326cddcfe4311688b1764a1804bdfb9f4a4393c785889049ec189e30bcc3985cf16bb5df69577cb13cd05781dee87e38eb13320b66171150f407b1552f9490abeaae94fb27501af08039e18a5f8324f049d55089c8703862be789bdd13bf40e8d0665d74ac85bc46b50fe4b9e93}
\pessHexLine{4582fb0e3d0581b1827284c6adc9a3252be59d34ee25e777b85e43d93b341bd7bc0822dc7cf8feef2c36beba650c53a2cf2ac649180220d595ff450419c6a0f8d9f0e996fce9726d5a6ee9716a8c62b10b1fa80e9a042d364da0d10c6395e625732ee11053e09465a97784f26073c806be4257b793c0736d8f4d12cdf5838ade78a94ea97d1195abee4b8caebb1e04fc53760020494613441f73b327ec12b2a9}
\pessHexLine{053ac1804444f997cec51453a81d8ae5400150c3e29472af327bd30193322cd4359d725955033db011b547bd9cc830cc418e85c8b1863f323c0fbdc38913daa34d6536502d69e543d7ad6bc83ee605e190872366f7a2f0f0d79f9ab165ac097d05c96c26db3e3be2b782e5f8f50fbcf0de0999f909e43e73f8972121b17a5dd863642ac6f3fa41a63a194188517257e473092e0819aeb53778a843689520c914}
\pessHexLine{c81c22cc87a8cf228b8fb80792904e40ab167c4bdb9777ecad3d73456fb21c9d3c2eb1c82b244f41f0eb349e6772e99718331f307312e143ea07abf382795e3df9b06232e22539c941174582ead3042681a0a6b319d7ac7fd2328cad52dce6fd5614e12ac066f9461fafdf6176e6b8d3735bc39b36fce8162754ea0ea0c10e3e5e6994d93a9da33eac4ac4147ac453fde505cb9662c1edab20862fe0e515b00b}
\pessHexLine{1e9b7947434c2b76e35aa99a75192f22929f0586f73167c0d75332e0102a5abfd153ad2a37dc70c04092f678dddd4aa587956c852c41d24ad4b48b065dfab57cf3e3bdf34dd31d83046ec6f352ebc05c293946d70948b33ba8db68f91b86950aa28e29a159522054a2c7e04234cf6324992ef9f8a60698806b5fa0373b9aaaff43137ff8ee6f8d4c581fb92acf200ebc9597d64b54efb32b28c6e37401571977}
\pessHexLine{57e2170db846c0bb7e0ce4f829d071b34d45b52aeed0d10a5f0a6c6fa3e9e75486a242f8c841fb1d05420b06f7925ac7b0a15260639d4696481260bf4b3d6ff01c928558053c09e8029f0185ccc174c91fca97d86a3c77275a4f0c56c83f1e8600de870fe6e8ccd4536bbcd1870f1d5663808f8115ad290663a4a0afaf3d86bfba7650a9a15954031664a92aa66621e032f481b05b5c28a040d42bf3389da66a}
\pessHexLine{b94e7cb1f2e1c3ea89d136ffb8e5925713f0bdf3eeb596260031c56784c895ca020b10f2e4d1c8c60aed4efd6b001b0ee41a8d74c4482102764b7c47ed13cbb53586687acf21be9506d93447f6b67ed3148f5f8d4a03352994b15263a352e78e555e622ed687290c98b39a407062666b9f4c0868acb4f7978987956fe2f3828a638b4fe5a47add54c9076997ad2512a07dadb19e1bd4226143813a52d80d5c97}
\pessHexLine{2294be382d9bd24222f61bff02facd9c2ad46a357ac124a0e756a9742ee413600d40cd0185d48060b162e02b62800bccc5ee2624d3617c0b34d5daa123db0ea556265c85d9f69c4bb2e00f201d5f0701c6ab84df51d2dd3286f24a2797d93256a8b54556c0057c72f8f1d197a9292d1122681436823e1a3be9d367aefb1c5b69f0cf4f2e284f085860df8c3977025d29f83305111c931097a5ae8112ac8b6c0e}
\pessHexLine{3e897d78340ea298d4eb1d642b2c0510009ae0f69ba606d06b9f80c3bfdc4a811dcde54a29697fecf4e8aade818b0f0f8128faf6f4d981db4ccc758d53a663c67fd8cb474da33bd6c745e8d75c86652d32d1b080c267dba537bccc0eac4d0e478ae82fb3d00f3073a1cbeb200798d12179fb4d86b3e85e315ec2074460b0db542c4ce4344e1530ca331517a0a5c5c66dc70dd27badf6a6e1cfeeb0711d8a5c20}
\pessHexLine{e199ae152156624bb728e0347043d1621e912b699593235b4e9e7109f66c953d1502c0a5996df483b8a4e49bb2ea34cb9fe73b6bcea1a4beac45cb52b495d56d928c875e6efaf917a258e7d4a49f618106259a47929b98d65f0d987c1430530330cf38bbb2b22d0bdb5a9f1269ae59fcb099d5f8d336b2a3b1333cb929519c650294bc5983ee32b66df5d319257147f4521b8039f28a8eec8ddb8cdeb7d67b17}
\pessHexLine{8705b2a3d6a083e42c5d1418fced70c6c0b94eb2e086a546a57534a7d7a6e4ff5fe2f655e93c7465bc075a956066005c2384e98b0194e24003c3f4abf199b9bab2b42aef18483ada71af12f034ac87bcb4160229e4d1028639742f3ee6df3a009a4ccd39a8f40210a3ad244eb9b4f70fe53391300d83327f296da27648c79c661ef3cbd9880d60847fc9d646e6b25fd662d313f958569a44254d5b798fda0a79}
\pessHexLine{6bd2832c95aa45f1bee2ef855ce10c394e53fa3e716fe237e4dfdc34acc5c68f68a8872daec43492573a28fc51892a00945d0ce3a23009c2cd249e635a9141dc0148c913c889c43dcbd645be2e46777a8e6bc2c01dc73e64861d71fbf66dac62f42e188a15ce8bd78928c3428105e9ae81e1a3e684c6a1e264d569b85af6df7f32cd68e69ca4ea0e3652b799787c82132c11c421bac3b3d5de006650b2910d78}
\pessHexLine{5870d521f865e30d844d380dd7e386179db143ffac6af7dcd016d65464e6a8df4eee1d4ef39a55df6f68b93e18f750da74fdfd064e0f6e1de10565a823dca1ac97a421c0464bae26ca52636720c7b5b1bc571dd9272e81219d61536d0606921f7f3426e77f11bf130d95c09edc3ca9c72943ee73b6632e8452de75c4b8d59fc9371b5fcad9d12e6e413aa70f5881eeab4b33c3ad9fa33ce5eda51a555e8bbd72}
\pessHexLine{6b9e9be739b815a876b0b500592a445561624a9c163263f3b63324eca69d9f429043d46f6ba7570bc6e62729edc0de25ba52c2f7a0de74d1ad84a6fa7644ca94951dfdb578ae3a28da1f9860b7d483143a4fd60a9fa9501d54318389d6330c07508652d748247348eefd9e5f12b47e97d0c4751736182e56a38694b29b691817c22fe45a5cd97d64cb0a19417d1e5b4e97b3268adce5ef8578a2a020c8500912}
\pessHexLine{880d510c057526c3987ebd924b917349337e35c21f0ce97d6a43eb6698e9e061550bd5040e3e04d47222ac8a0aeb77dfa3acc07541a50cd59b90c3d473f0b2d79ff042ffe8a45b86b45fd2d5c6a45b636833689db6a9d264a04b0d5cf234abc4b0ba9475786d7e3dd3236b1a563f6a3cad07d3f0d72e6c98168e417e425c9b1063263de54bad0eb262fa7feb7d34f46ba8f7519dea16f293f7acdd266587f0f0}
\pessHexLine{d9d86959bc97648ba3c9a13beeef38fc8a851f59249cda82543900a3516efd48bbb75b9fab983168eb7873ae3bd9b7575a553550b6d118ae76b63990db3e8eb3fd26ae841d8b543d19806d1a326d870c3bf47263aa17c94776acf4f84e517319901b372e21a3000ed14e87abb63f6f90a561a10f12a9a07eb005acee66e1a6e98b757b65fd1db150d90b947c3cfc76dfac5e23ea4c1ad0b6031ca7b73f468402}
\pessHexLine{a35bbdb1fe06f199e90d971a8bced654cacdee4dbbff8895da9bec0e45f3f0fd9fd93ddb505a7a61da68535bd6f639119459dd97f6049eceda7de50dda5b9b4997c97d3eb933c32c7f4f16f50e32ed4c47cca12e640f3ffe1bf09ae2dfeffc871fffd39d0ed5699d6ad8fb15e8d8d2af5a1dac667af586468591e91594bf93a2ed81864135352dc9d0c70f7b88d9498eb97388acde9a9e0e941730d65befb759}
\pessHexLine{506742633eb3951e934eb468d2fa1a7473d36e92e1637fd84eec76e41b9d9ca3ef37733f3301790f796c9922d5bb25ef9d6efd9ae443fe65fd7ac3aa310f57414745b26b6cdda02adc4f3753921ec89f525ae3a5ca0014d40350c9d19ae3414f6602fd094178bca3eaf8a772668301616b5ae59ce8cc67286c4c065ae53f0c4423e24577f2a3e723f5b9cd96346e7c36d9235055eef93159dfac16e6ea3f16a8}
\pessHexLine{3d83c89474293075e63b368ae99c6cf682e56b1511e52fccec4700f9f037fcff54fc0f504b0304140000000800000021006dfcc1d7f80a00008b2400001a000000416e616c797369732f515241434d4661724c6973742e6c65616edd5acb92dcb615ddf32b9055c8114549534e16634d527a58b1ca763cb19478a11ab1d024ba098b042902ece95692555caaf12e4955d6cec2554ebe20fbfc80ff61be24f75e}
\pessHexLine{806c349b3d0fc9c9229a9a693601dce7b90f00925553b7863d50bc5c6ba993a7ca8885687f27b59c95e24b999b4207d24efa586a53b732e3653fed63c1f3522af119d7af866903addf7cf1e0d1678f6a95b5c288675ddb949d7edcf2b3e9894f78fbb0cb17c204c19ddb3f61cf0bc196560a36e7952cd7ac9eb3a6d6d2c8a5b87d26e4a230ac0491349bd72d3305ce6bd9c947cf9eb159cb555624c183b27453}
\pessHexLine{a42a442b0de38a895553ca4ce2e2b961a666a0d342822c4c77332d0ccccd652674c23e5782960705d7c4a0125c77adc8590e6afc54b356bcee247e6feaa62bb991b5020e391022651376fb4ea0782574c33341a20dba7e8a7483ba118ae90c3e72f6502e3e6f44cbc1c6da0e3ce26dbb7e54b782e19f276485df2a09ea56f4e684b74612d34f44ab44f9ccb45d66404036f20fd118bd1b265b5e6ef444b45567}
\pessHexLine{ac26eed50ed54fc49a3d164a8b8752b113b9accd830ceca5d91742cbbc73825ab25b1878cec19b41a0e06b5d35c0069dab4586dc8260c95b496f7eafd811bbf8fa6f7f642187a727c045b18bb77fc5775110f0d9ac154be620ca8e8e99e10bcd42879693127ccca37eda73bec029fd6c1e04b998b30c0d121aa08ee33c82876772a1444e965201837fe18ed19357a07968ce6aa622165a0802630d6006ff0115}
\pessHexLine{7cbd2d0633c9929740ff1868ea0d8b947e4cd2b460a6d6ac07b532c08fccb9198977ccb623d3ca956c66f369ce5b2c50733ed35ff6827b0c42e92c1d926938335192cb0abc0cbe89ac3fac12a1cf1366b94894963c86cbc8b08874b79c9e937afe04f87882201dbb7c2e5b6d1e9675f6ea1222213121e686bf02436de78f6446eb5544145b5171a9a45a5c8f600ec6da4f30685ab944cd211980992a523715af}
\pessHexLine{47b43d2d8028bb75cb93025f1cb39ea135295905554979034193a7244592ece1570ab530c588a7a7831d3f9ef2246a3b5b1314ab86bdc035a7bb5cbc6cb6c584c2e2c41bdc561450b4a567048a02a4ccba1100d4369f8aa8a70af2c0fea0b1c2167c295841a1eed34bb35a2d5a1fb102124b2e7af56a0545e3c5d68ab984b465e2f1bb53c60d30e85981019117917fd02eac7f7aabf72e27d032d69eb117deb8}
\pessHexLine{f360ec398a88c3a3138b3bb936768c61f094751acd568844afabaa0fa6f97630852b78de4da9bd15af704764431c4b5c4849359a8ee85c382bc2d054a14f6c15ae959ecc16904b501c9c4a496e154d040e64d2942f5a21f48fab20493d410033370973dc60c1c212b689985d8907e8a17b5156f13a768e9f88970a16a6805899ff1794198976717e4e6fb42f7f2f2d800fa055892ab57392aa699d12176fffdc}
\pessHexLine{67ab7817afa7304bac7866d809cf7391537907972ea4d17dbe99ca47a4b9545f610d5f8a896cf1a45354de41e961d246a36bd8c0690601dbd66cc5d6364cada200e244accc207be80b8f184ead06d67289d49f024e31bc12030da2b6080f87301faf0656919d7939e5b5a51c61e37a9b1ad7719f9839ffb319f4992d74b29d2117ee74a043eb098de326e7cf4daaeb4eeda06bfd5ef8b2ea438b7b04a8fae6ef}
\pessHexLine{6b980169ede8f2e8b96470ddfb9cb4c2e28664872f6b7671fe3d8328e9a859d94c8a8e775fae2793ff64322208667509e0a6e433ee2b484b2f422dcf9d57a8febc53ac60c7bf60609470046d9c53f4460bbdf465e979b04233f64fa379eb882858b45eded0a5680b7d8db68e6c0f65e31efe39dc17a2155f4c856768eb41d229b94cdca41b842756f8fdd908429355f009e8d7b487a83119fdfb5f2e988b8a44}
\pessHexLine{a8670648b28b6fffb18ad3b89d9717dffed3557a948c92190a06b9ac5f62ed37f6e904ed124add6a4d2d5ee57ac5914a2e0dc695ebfca687addb37bd01ab86266b7ac1ad91a5faeea1370dfeebb3f2beee014b8d9de9f4f5d37aaf21c934d7c68ab55a27f7ae90cc8ae0fabfd59a7a8f0d25adf281d2e140e9125d2608f90e2d56ce9bb6334bc58a76e3944bd6bddc96a9e7d909d7b7969e37829065691c3aca}
\pessHexLine{36413ac22b568c42725f8b1d817cbb31835d0dc84a9bdadda0d977ae91b86dff35fa62e758531b5e7ee4f8fcb8db4d2f7962a068720271b2364deb3964cd0a36fb2095cd05f3a37de9fdea3a1d2e8ea63a2b972f7f787b747c93aa1ffef0352cc823e6a5272f916f65e568d3630cef53ecc4309ba798cdc75938b5d0e8bbf74d82a44e9dac35d49d37e382f85efeee21f5ce66f6ece1e5121b835789195beea7}
\pessHexLine{4eede24d8cd987d4c57759c115a6ffb04fe8fbf7ea5164f773b75d35bcd60a575d3620b96cb66580e525f5fad7c9faef403d4968d3d68657545be799abcb6de4f6675b3bf2333c27bd6a43ce2ebef98ea95bf7b6f616fe3e7123ecc4ae2ac593b32da633393ec301192ba9b1a1a3c4c2f8ad7bf70f5faa9134baab122ddf0892e7f0408d760fbfe6868681a1db3ed8cad070b543874884a05374e0387aa8ecd5}
\pessHexLine{b3db0d984d3eb23522e365e66222252217e77f81a7fd475031f318b82840922564feae72a4980d7a69c37eea28dbf3b83bb7ba468325a341d4631472a87b5b1ad0001aafea4a140b3f5a6291ee75a8678874da9668766f1cbce98fee6187af4b9342e5489bfa2cd5a29c3b1af78902fc6ead36b41a0a026cec81161e3a8086752516882a7874c7ee12e01f8c0d816e464e4022466eb0513ab5c7176f8401ebba}
\pessHexLine{c35caa493fffe0e5e1410898032d5f1e5e76f09496f599685d5de22d222f3c7c197e7010aa3b3f8ba223a4087fbe8bc02a39e08bab4ceca991ae063540835cec2a2ad6acbacee1edaff0e38a3adb382a186ebb851a03b0e9db034f4c10ee7a07608ddf37232a34d4aa869d4953d08b3fb0795796806a073997ac2f63f51837a80febd5a0afd776d24d84bd33785c6385b15b7d989de2e2beefa4c0079fe0e9b8}
\pessHexLine{e1335902004eda7a2e2135ccea957f12e8ac77cc1cb6862eb7af4e3021be9cc8a9272030dd6e7e11ab882e403a7e58a423347391c91c53deddfb8791875b6736dd003fc8081a024d6cec479ad1c5006220b9e7b1b65bf4b40715f5040b7f1921130139c623456853e2554f6f0f79408c1333b2896d2e9e5e0aeb30dc436b33cb8520693cd02683a5559d832f2157174fdd884def24bd77fe3160c926987d707d}
\pessHexLine{d4efe1ec590e1d30f47239e31a1f617b5652a7b08bb182ec13129d148b8fb63423d884f4beb13161363181ee056901c51c23c3038a9712299b4102a69428303939ec40eb3f50c9f09e8d7db581c760943d1e004b411e9b1ed4d1b6272cef5d910a331c2e6d403b9c207947f0166f33dadf147599dbfb4eb11420b3ce0a917725a429acb45bc746bc2cd30d156d13ea648f60ab42f4e324db89fd92478a307693}
\pessHexLine{1b843e6c70273fc36f535c832155694a04838cb402ca1b9436f7578ceb195e1a0fe7febc5da065c2bba42dd42ab08b47ede5a10b3805993b555df5a14729f077be4d5c3431a69638ddfe71db61e20471a06a85f7e9a06bef97bb760c2f0bba19846f130c19d1cb931659e3720964d07de38686ca1c75351b7c6daed6dbfe7a3dab158a8f4d3035791868b06fafbb45d11ff2e0ddb67d13f47b9ffeee9d761f74}
\pessHexLine{dec966f6d6cc0763a70514b0ff01fa2ce22eceffc40618c6ef05c08bf3ef5d3c87375806d8414e432678ff2de4010ba99fa2eeedff262e4c5c18f828d43b4606aa6ff086dfba1a090017a48ae73a9b828d03378a168c3a31874d26d1e38bd875ba5e187ee8a21088c5bf4c2dbfed29b1778e741a6c55fd77bc178d9c033c70853738449aeda378103a74d96f5b10ebaf2d5fe08c182b18d7bacee8094f90e2be}
\pessHexLine{a8d1b7e122530553ad4820548ebf13ff19e63f504b030414000000080000002100908381ddb10e00008e38000022000000416e616c797369732f515241434d4661724d65746164617461576f726b2e6c65616edd1bcb6e1bc9f1ceafe89c3224655aa224c7ebc4075b59671759ef3296021f828868ce3435630d67b8d34dd172905bb0d8dc8200c92dd8cb029bfc41be475f92aaeac774cf43a21cc709622c56}
\pessHexLine{647755754dbdab7a98add665a5d8b382e7d73293935fbd7a76f2f205af3ecba42aabebd7657539c87a604e36aa5c2e0783870f7ec47e5d64cbb25ab175995f17e52ae3395b949b22910c96994a05e3b1dac0ea92570f5445fb9962db2c51a964bc48060557d9956052f02a4e595c8ae5328b33512839610f1ec2f64ac8358f059b7d7a7aea787829144fb8e2c4e8a05c8b82d9ad590adcc63cc72db778864707}
\pessHexLine{2baf3635ca17f0d41e9193b2882ba1c429f15463d9f5d7c87d7bf98c2f72a1c97c5e287121aa53556de0f12b61177e29aeedc799a8561b050f5f161a079f6f5695e572f2f32cc6655e5d334bdb5bd25c3ddf24174269067e5ef1ed6020859a976b84622bfef63380520bc1956407c7fbf86f305857d9155702d5525662c564f64ecc733197225fb2e82d7bc26efef09721fc793bc1ad9b3f7e0f6b4fd9975c4d}
\pessHexLine{0ce864b5ae58840bb99aab6d395f975b8d3e990c0703be5854e28abd6651e1883dad9f4114524c48f500303e18b2683a2a8616ebec36acc526be14ea84afbb3067f0bc217268aa93f24a54a9e0c9f3eb53788e80c4e08a836980e2d8ef0c81dfb388c3a71759c10a76f3cd9f35d148c1da19bf607c58a344e525ac2e78ce8b582467422a16adb3ab5231ce14e024f4f7695116024eb2624fb2153c13e8490274}
\pessHexLine{054e23055051a502e7e0e3839f4dcf0b788801837f1eb5492e8a0b958ea372a36496087f1134058fc46ebefd81b000cf47949b55030b568656c5200594d8e21a50530e9ef806bfa2474c14bf1473be06e34ce6495582ecad5cb5f54d1679195f32e036ca019e685b2a395289cbe2a27a565d68729a57f6c682c836083046fbd596fdc6c3314cfc9671c5727f1be0fd3d097be22d441c76f3dddf7376f3d77f32}
\pessHexLine{646cae6d0ed8db93f522c421896bcce8e0e6bb7fd43a5af30a028f12d50e3a52640b48a9bc1c4eb620d3d76839dffed0dc3a83adb3eead98afad428af19153480e2e9ee2b7b62198ddadef2bb30a4c4b4e569b5c65eb1cc2a8ba66513a89d3b204fe8d390e59c338e860ab14149c28f620e416201024ee99ab272d0b9fa2d7580324b6d9a6589679c2d29fb272252eb883047d771e5d1b61e4859ab92457a558}
\pessHexLine{03569824f32abb4815069ae144551cd841262df5ed02a85bd95bf13106c691830c1a020269cfb302fe5b6f8c1dcc0d4d42320ff0ba2b7211c00559ad3d7a83474725984e750a79079ed489bad6e9d4634a8b03f263185cbd274eb2ab3a304fcfd361871a87440b5dc1d180684c7e00b46953fb027c33028b403ba413e7a60a796f27998914f08809c65bf730606a3dda3b0b446ea4772bd1b3bef0de21de98c4}
\pessHexLine{7b3402313cc150dce5275a0e322d81c723827a3a3d9fb225d82aab96f9decd377fc24c0556b417088b50ad95bac8b15deca9c55ebca088d04c9a15a56c9e1b6d3d6705c4ac44d4d9874516049fd4ed3bbe9fd387312ce90fc761f8cd8a4c619984eee0119a57585665c5854ff1c02241d9a06a07faba52b5f53c1f01e84340716ed3b2b03998bfa584c2eee41f383f1a696a983de130c3a9675b5a718e56da69}
\pessHexLine{e00bb7bdc27dda838805fb70185077dbdc6da3f763baa5d387cc3d767ad4a470c41c8b0014a7bcb810683c6ed5a9e170ecd66889fce6089024d4bdac2c206cd48e05095c3b16da89b617972a3098685bb82b5140998222b531df30723c1d1f8e20408c20728dc195e0131534c53db24049bb1d9581d93fc17d3fe334c2fd7ca7588fae71b5a7ae1cb8972535d926464ce9290a0acd93c9d65ae2f6ca01aa2ec0}
\pessHexLine{330ba81ce00a1deca5094100fd341d973af3f88e6da1b13c8b9e6395a20bbf5a7e0ebb17972715c6c609185f25a444025665078f4149f01cda819103e0555b11103308da284e2cb935b232ab1907324ecdda3cc2727c66d834ded553d1cea9db02506b7b7505968061e29939f8e47b999da1433d4023ea910246816c2045452a856f29467fe4fd7c0a6b8f47dde2afe95f377dd8a837147d0dffae09ffb84fc5}
\pessHexLine{846363401f23561e47e3db0c059dff5d40af47ac73847ceb43827998f208ab578a6f6ecfda90a95b0020de86fb677e92c57d15e42c92c8d746d309f48186a5fbab59f657235ace46dc4bc5a67a594765af34ebc83ed37357aeb0035feb8ba616a71eb08ede0652b4d2404d945281b5f70c0b4cda80e776b9c74f749349a0c22e79cd6d1f51834d47016775e7340ed69d9d2c08bb2b8d4074d96be51471a7b104}
\pessHexLine{ca5646d98a67f90776ebc0e18c7820bc901f8c42df869cbaffc9a3918952e7d3d14bdbfdf57a758830b46e7e8b632306441587528356558bfcccf035aba9624d682a3fb52d49d85515a8b6c1938bef501c3456db01a047011f3900e806a731a271eba0f979aee619640cbdec6adc108392c55e08dd01858166afb186f608e500d5ca661e438dd2a7c595c8cbb50807338ff7c7c7649a20762cbdc03cd1488ff1}
\pessHexLine{dbd1707c342a2c11a9c45a761339d89f1aec4747408f6cdda2a90c3b896ebc5edfa88bb90a72aaa8e6c2e0dfddfdd3b33ea7241cb6f4a0b1500ebaefa7c7ea810f1f39acffeeaae0766ed85d1117c7ffbd2a4e0f649ef8d23be910581db2daee32bfd559e69eabb85d6fc8a2f763bf61f57809f8688760d21370efe9f2e416f5ddc5bd39dfa31650eae95191c53d0224d77bf8e0013b4b05bbc05ed50e804405}
\pessHexLine{4d1a4de197bc02dc35e41c08e79028377a6e0f21c29bdc6705fa012b219b67057da74935a3390933e33be04fe8c9fe8a171b1957d95afd58d254df980dcdeddd8c99a6d5f325b05d56a65abdcba734ce0b42312689e2a5d5af4ce1cba286b1e08836f4fd623836e3d0b5a85ed1c9d32eb486de863bfb5da803caa7cdf0d1ed503472c2e1a76d1d5b60d6263c49d4fd6ca7248c1d0e3bdbcc714b0235b86fc518}
\pessHexLine{85e6cde3dd418e0835235fd2c5cd2b5e5cca89b802bbd2345ee058403c5b883ce385b91efaf4ad883758694cd03c09ae3e24b84399a55c0abc5af1480edc4468908825a341484f66880e6d48876c328a0e20cb98144f8b98cd47ef84e2681bd3636ffd70fc5853d78fdc4dfd3d2df07ed657bbb2f619a821c9db8acd6a018e572e590ef2adc06b629c7c5b2519b178be3de071554a88bafc42221a2f7ccf068f}
\pessHexLine{0efc54a3dfcf4f354eeda7603c0de534ae166cd70a046706a12e4e77ee706bd30918681c1da799673828d367dd510fc2228dcafdbb47777b19dc4e0a390065088ed20623ca0a90be15e9031d24f51567aa6f5103019bb5b909887748584f04306a43a98f6dc611543c0f8f87431a6ec2ffbe4757859647e1d513d895c00e0cca1559560ad8e2433025432526810221700e900a55f3da09b08939d77459641804}
\pessHexLine{b88ecbe0492e124c0526a8d8895617a4f120745f17ff0c6de0fb6fc8b7bda56a5a0bed8fa2860f9a65e0f4e000a440df1e1eefd771da0cf9fb9999bbd417065a4a8b463c86c5fa1e40371a34cf6dd8b97d8c6e63d7397abe2a9379cca5eaf4ac8eba8c6e473a329f3dac2994eec3bad26d2bb958a730257325e2b24abe282fbaa3dea33196cb546f87189acd9e3adf14e850d08f0ff64751fb0c8cc0a6ead73d}
\pessHexLine{c0e127963c0436bc34efa6dc797681717e7f1f0b7b1df6e9c3f4fc9351a4f938a048ec03c1321c5c8c7f02e7bb9e039ca7a7e5800e65baef1a86b1f69f717d070d3c6578c9d18d3e1d59e33c4de10c6d9af8e904638e7f218d6c1e8edaef15100ad521014a8dc8a2d7943dbcb1340af17e113d38f744533077bd6bf35a8539bed9bb34757677f772f7545b3677bdcb4adca71d2c75006c869f9fc5b19072e2d6}
\pessHexLine{5328b9132cbbfffd66e96ad76669f70b518990f283dc7eeedea1ed78e7f818c7dba3c6cd23087358df1cb626308433d4f795aed16b0f6b3d75d02d575e5e4c1d275675037f704b4fe2c6b4b68bc20e6a5bc359ccb0c31af4dc902a2710be86a8048a70f8c8cff800c37b3b66850a6d0134146c0ab8278d12975fe7254f9c43bd2ab726e09fb8439be1addd4b3e1ea5108d2405d706eb43ba9cb0cd2e7d3983e8}
\pessHexLine{6a4a7b16721f9ed4e8a6ad18a971bfad91be0a9a5403b773303909bb8e9df11a31a7e7e45be46db206da17650dfa4059233519c3e60c0d928e25e50bc36fddd65b4190a3d9f46a23b14d0df70bc571ce25f1dbec835b99a65164bf5f8c9bef7ea94711ae1db4839017f8414908fdef2d75a0c8e23ff9b2887cd71906497bc6089be26f49fdb684de63cb9d89bc07628d6faab8c69ff581553cc936b634ed8329}
\pessHexLine{b7b34aac1db1c45d4d74182b9640f733542c8dc2bb82a10d4458b6fa2555c3526fbb12fde0d7a1f5ed82a3692601c1eb0a4146839010364c94dd74c3e4ded7b8056bd83ae34d13fae011346806dabbb5bef322c45e86df750bd27107b21a34aec06abdf9413dedcb9da987ef3dabbb811a47c112a2bcf1509af03d972d97fd4542836b6f5ee5195bfda2869da7ac0497902e3cdf665b7c8997e7b284a330dc6d}
\pessHexLine{daaf337b538101a6c2c63075cfce6724044d66bb64e90f0ff090ce5180e3e3ff781ae09ef1abf55dd380a89dd90804fbc4567ba177a230bc98f941e758613832e730f65e93845a59ef3d4cb0cf875aec4eef56247d39bed9ee7797163db7385a8478f87bb67996bbfe5e8f3519ecec42bbf94355227307c7468df74b2aad49482b9175d43e6668fa11663c8d998b1422e91e151cd6a38cf1e17074dba81dbaff}
\pessHexLine{475ec78f34774edd04ddbe62f1b8dafdfe91cac7dd3be46db3233a8563cdef024ea8247cd47a59b6f90e08f520e6ed8f5b5fd8eb6d5cf0f5d1ba75b1c98940eccb1cae636a34368775df70a78a7a1fb475d5e289fec3dcafdcd19e605afc05de1672a06a72e30ac31a25c57249290cbe6710332a1c7a4322c1104723ee3d961571bec11752077899e5e6e400b4866293eb374be41edb66f8ea7d518fd96950fe}
\pessHexLine{c066dafaaa3248919adeff5c5ed4a08257606c09082606d717d0d56c48b5808c7f665cffd8805263642f510d9c7e75c77ff5ff54280562948638d411eb5ce81fa04870bce873ba58087e57e2b7524377ed843f50a10fb29998b534c3917cef433419360ce9335a393b0c19262bdf67aebfc360df18c30e79f7fd1eaa91a6a55665d48a90f528be1d26db83f86630ee0e861f2f039967a3cbc28f7ed52060b3ff}
\pessHexLine{077cff02504b03041400000008000000210088e46637a80c00006b2b00001b000000416e616c797369732f515241434d4661724d657465722e6c65616ee55acf6fdcc615bef3af981e0a70259ad6ae6ba050a2048aad204563c7b553f460d8c4eceeec923097a4f843daad53a087a248ae058a9e8af460a02dd04b4fbda7f7fe11fa4bfabd3733e470972b29ae83b4a80c4be47066de9bf7e37bdf7098ac8abc}
\pessHexLine{acc56926d34d9554e1cf9e9e3e78f4b12c4fe7b2a8930be5257b3a3cc9d34d96af1299eeedf259992c13343e88d5ec95e7ddbdf303619bee24d95cadc5854c93b9ac933c13329b8b52557953ce9498e54d56abb2128bbc1475acc4659ca74a48abd44296224eaa3a2f37a13893b358c8ba56aba25634495d6ecc747882965a2ec53ca90a59a3635289592ccba59a87e2ce5d2f932b852790f9e4ecd9b356f547}
\pessHexLine{0ae23d2f2f5426b64dd2363ca3d99b54fd222f5f096724d4ac65aff11949a096fe8c4f9beefa532c47fc04ab5eaaf2595d36b3ba29956df8a9dad8cb27aa5c3535db4c4ff6506595fa283117a7e9322f933a5e7d2a2fb75a3e9785f2bc4ad5515eb0c95772fd8992653d55b2aec4e4fe11fd6c7578aa660f5551c7e21e1e7b5e9667b37c55408129fc51a919ebe1a5f94ca622c9aa5a6630a55f9409c9dc88e3}
\pessHexLine{13313e1a89592aab2a419fb3f3062ec703ff5f7f17c7e2f34da146f8fb50cd100798f2ec5cd08313f1c08e086bf4e93ff7bc0b5926acc1eb0ca3af7ef3fb5f095fe2ea6398211357bffd1db58d28e4ee88cf113e70e68ac24e9479532719028c42b2e2d0aa2f73919bb0145533c5fa2b0e1f3c4c4ab4acaad0a34974d820362f283269d84aada6b88e9342543399558198e630959ccf13b28b9e86ec05752bdc}
\pessHexLine{73c4c9e9b454179d4a58ec60c2846d0fe97973b5d03aab3905cdb120f7fa9fe8141052f89589452147e29f7f109f6907faa75975a94a918d60e5134fc0a3058fdc8ee9b0c4ac18ea2ff0772d4e3e10fe3a1c077ea78358879351381e19ab5a55750a934757f295d21655eb224d6649ddad91551705f25b954820eab468d2d48337601e25527919207c6669334fb2a558c824a5e82fca7c2aa709050c9b0ee3f2}
\pessHexLine{52adac25a2151ca26dd82ecc311296f3a4cce76195cd4f5ad48a373aaa78bd64fbe9066649552d0ad713fd7ea607218edba96f3c748a2516474a750af198568d62dff06e29348f2c8a74434689d479942f221814998607495697b958585188bc056b34cbb365790ab9ecbf731b1f035100cf9e877a3ec7d90bd1f334fb9917024908fb0c61ef0f2d6874aba94e8a5b750386eb15416879299eefe05908158c2d}
\pessHexLine{5eb89d2b1420916730d9f3cefdc1b5c39d75d182ac7efbd4d3a1dfad636154640d68b2265be4e99cac1eb6ced25e0424015142c048c45e12e5226d3db9161169222b64ce5a5c4251dc7e2180b28ab4d05dbf1015e5c87a8326dc0a846ca48770eec1d94e3d09751b74de70df6ffea1432546b7f5261c5f7df527fc9988ab2fff4cc31bc55dc3f1897333a190e279780a63e0e7d7a354c41304f18b1db14578a9}
\pessHexLine{92650cef9b758c4e8ef6e55a04029069f50734c0e45ed5d646aed16006aa54e87549f5966b016ea60930dcdecc549ada3b06521e18c261698e24592425221aa52ccfc896fc70642f346a5e7dfd17ee15929043dd95af035448a11fb148f388ae9d475a01f38c6faebefeab8651e62ee029a9a12d852a417956a81c1d63d1e0692a5226488ee647735e74e89d6682b8cf4654695e13c15117c95c5121ae63a409}
\pessHexLine{a1ad4ca94477f4e85242a1574951181a4466e1277ad57e4dc519b44992255e3fb645962a2bd108075a34ef82be3520e331f7d0e48902f72888288e61bfa300ff68d9d41c1d8e837565c399a0b506e2534c383ad4625d8513eeb1623be0766c73c4cd121a6b9a74805163cfc7903fc4d9d885146b50872e350fc47da03d862b68ace7676f71c4b33d51c99ab416f94228e3c196698221a980ddc59074915489f6}
\pessHexLine{41d52c16c9da2b1107e51c9da71b6e2e4cf81388839b344ced5aa718966b8251bce6b866aee86bff68a7744c001dfa3e78fea275c2d875427d7c8c288d5d2fc44aceb7bc8009451c8e771ca55d12032bc8238e371c5f5b8794d4de5b885f57c727753512254fecf7bcc55a909c91e3bf5675b64a9dd732355311c47c3b22e4a6b6dfd34bd25a5db16e1588a90a4c5a3db678dc5976a1d29c52c35052625ce2c7}
\pessHexLine{077e76381ebd9cb4dde572b8e7bda383270419d9815f83dc76f3d1f8c3b11d6fb740c393b0b00357061a0e775404630743bf001e084ba9d8e5d194d117f41d1bbb4a616236b49087e3f7272fb39176166dbe8e85ef4f5efa3fc2f2eede1f8d8e4901fc7a33bafaea0d80cb6c0334ee5704fc25610f5c0207e8595226d3c7e2fe78728441d9a8073a1de45807f1b36b9007eb6f83f4d15010eb694cbc71ea43e1}
\pessHexLine{3f92c2fe63be3af0b72dcfcd64512c753cc65ab9e1ee7dec68503f4d697ac4708f695a08e926e0320b698c27ad38bedb923220c225a767ecdd093fdcee68d92025e0b140857fc3bd9fa2aa84688b52159505553a004e86e21265cd6ac477450e6c4a2e40af474c49e60defe700e32d15f9a5024d3110e1f0acceb8c163890a27ab3aa2ae01fd8a564d1a9054b548f93137a62a40e95611905173844eba2639cd}
\pessHexLine{6c06c9498b48bc288b3768b61b7e5d13340342a47114d9674305c2a5103bdaf3042f4c17284c9b43e43d890dc7615d6257273e8c02be9f68e8a49f25733973638dba5d84cc635ec78c16615e5244a6eed834a384d2e9809ae70eaadc41b63add380ae1a8117a1dd11e1d36d1da1b1437bdce7b7d26b6cfe4666b052e5aef9a0ed68206c18751672db04162cb6da460831c0cdfc063764672713a6b6f84880442}
\pessHexLine{5b0ce6e8c1d9e1d9e1cd69cc7901799412f8237ce77a46f933d26618f7a49ee03fe7a265f967ef89a2a96222e1f57ba2c48eb55b27d94d1ac3b5ab82995f88a6a2adedf92ef49ad8fd7ec177885838d0ebf28b1da4dd2ea1d7202d0a7f98aa6c59c7c657bd5af5ff8ab7b07db7f703deede2ad6be280bc64ac18a1fb3e04e68bedec0a48437aba1f97d55a628b8b4ca6ee3dad2d759cd1bbad9ad44e6ec51f2d}
\pessHexLine{386fb1c8968759366901fead38a53464526320e79255c5a4d63076f6b5e3d1cb525d5296d17afaf10b96e66b9ac64d3782cd7463a256bf0c603d6c5d71d19848acff84ac654569290678d825d12a9f33e6b43be7074d9d2f1621bd9024557796591b112d5aed562f2d9d72df67e87b9b6c3d73b2536804bd2945b9d32db2b46f445df363a7de4fba7abf5bf17b19441283782b57f627018b4398f3db86bc14ef}
\pessHexLine{bff7419fb038b59e63d1057e2dcb423e72c48dcc5e75d60181d20c1fb4157aa73edb5e13ddcb1020f3fecad7616af62cfbf64da39e6723c763b71d6f5cda1f7acbb13d4f47dbe0e6f289fdbc806fc820e430eda41dd2815471fd40ca056e15eecdde96644b541cbe61b8c6b749f7c35ba7cbe199de7b1a6418e6238c4170f7784485c6db25238e01cf024752af3c5008ef31a92d02dabe0b5cbe306446bf9902}
\pessHexLine{a840084271ceefea6dcad13b0f7a6db152b26a4a3cb41bee521472d39dd801b01a997a84bf89d22721f68d96b9a517590bde5be7fb4e057b6ffd990e7dcf5bd42146749b570e7dc2e4bcbeb89e2eedecf6f79297ff427e143bdcf09a0aecd65f1e87d065e7396675d38a3c71381e2e8c7648a4fb778732f615c8839c8e707a2ff7db5232c206efab37bb2f4b6cb2def0fedb6ceadc5daa11cdabd923b175c2ae}
\pessHexLine{dcdd0ae8529b9ba71c5cc980d15cdb7462fe53766b79a4ae5d7a23eda7cc3de948cb4ea50f06faa37927e6f52adce00ee39a57758e396e2880ef68f29deaf8aeb4de299db72e9c6eadec55ca9898c676ad1caa8cd4d1bcf4686ba3a98c7bd3737fd5bb3ec49dd217d32b0bd597d64df496f363b90eeddd5b48dfaa56fe1c654b573d8235037101379803c9a172194b7d5c8e5284cae3d1fb2f5555d0a4fb1c01}
\pessHexLine{f5304163a03744dc59ae9c238354cd97145b9529c9140e4307e576eebd6573a0d8bd9b4a6a4a9f291577ef6148abccf567f65dc1a17747db47fe14d41a60064f76f828d1c8e98a8e5e239664beecf938c9925a9d4e559ac8acfba0490c7ce3d4b1108bf70c6c8a90f82373b5137fb4007a8690f9211d05d8cf56f4587d2ed04d2c9743733ac1de9b0ed4b4ddf715b294ec7c737660e7d12707ad04cb2606c4ec}
\pessHexLine{108d9eac5dc50f1c6d9d1306dbd47d79d364091d688a3a41dcf2e7301044897087800dbea0dd55fbbd8d89ca4cf2575ece995c894db9ca1ac2b0a2f3134bab90253cd6c99aa2a985c6a45e3ad8efcb226596595d6702e24af6e12e97729ff609943d32de367777c6d8b6f0407bd71e0a7fb6b51eca415e138020cf3a4c49913c4b083030a2c39d61c71b62d428ad416b6863ba5c8bd2958778fa5411f003658a}
\pessHexLine{d41c0d5be3d9292352e77f0b48da9a7cf5e5afc51a56f8e66fdd67127c5c7ad314039f306c4dfb563b83c070f69b7706ef666ff0dded0e3a29df413e9932d07298edb23680f0011dda381bc6819d47b00b079aebdcaede0c7db6e2792a9bd3ffa1af49ff0d504b03041400000008000000210011dc0673e5060000281200001e000000416e616c797369732f515241434d4661724f726967696e616c2e6c6561}
\pessHexLine{6ebd584b6febc615def3579c2e8a50d7bab4a5e476e1c4299c5c07297addb8d717e82270881139928890437a66644b6d0a745104e9ae281064156413200d904d57dd27fbfe08ff927ee79043bd6cb841da1ab644cee33cbff3cd191755535b4fa746952b57b8e4b72f4fdf3d7f4fd90f6c312b3078a9fda2898a07569d6bafed83b341c68b62eaa3e8f0e9cfe8d55c53dd8dd254592a4cb3f0d458dd28ab1d15}
\pessHexLine{de51562f8cd739a6bc9e694b79e11ae5b33929934737852b26a5a6b270de0d695a97657d8bc5931579c876aad25469e5161683d840d95c671fe3798e0db55d9172bc306ae6b034eb8c7058942f4a6d137a7a1819c880c64cd3c5d9e5e59e33515437dad0bd71a2adb8f46fa7b96a7c71a3fb81970bb32d05eb55aebcfa5d6d3fee072fd988ed91ce5019fc551b9f4b6f179987bf61e0d77a151e2fb4ad165ef9}
\pessHexLine{a236f75b2d999199f70a53787d3ad165a1cc455dae4c5d1588cf736d9c7ea730edc3693943fafcbc7aa16e77465ea9464791d33ead1b5648955abeaf95f513ad90d5d12f8ef86767c14b9d3dd78d9fd3ebcf301799da6475054428ceb1d399581e953567aa30ce2b83b4c48d2d58e78a8e4f687434a0ac544eb27976bd50254fc4fffa071dd3ab55a307f87eaeb322679167d7c41327f46ed89178acd99e8fa2}
\pessHexLine{1b650bb1e00f06bbeffefcf91f295678428cc8d0dda77fe3b14114a9c9c4ea1b7aa173c629c47ed03a16bf1fc04671c016a9c1806be0a9d4400fd152d9997eda5601437162e1e29c261ae971a4a60c230676280a14830421f2daf9a4ad27ccdb7e622da1accd0c60af657fbd6049db40cff594ec825de46cc69d1b8a7ef8a277e4d4b85b8c9901c278121115538ebe142b50049f12361a0a0c2609196d445457}
\pessHexLine{74803996503cc5f7924ede46346ad4e732190d97c918f120d2a5d3d42014b20ff9d743fe40a820b4b6ba620bd30a5112ca8859dd31c5f1f8a3f88d27b1397c36181c7332f0f1f5e0ee2f5ff761886f75319b0378d06939723044dcd832d4b6165ed83a4f9cc94f427d5c74f490c8024eed64858d7385229e966ac6237120a634abad0556391c5563398f586b6fe943ec1ef2f2214a2bd5d769a9a79eecb41cde}
\pessHexLine{7dfad72e466bdfd41576a9a6295740c52d2fafa7a95e3690cc9137ded634c59303dd526db0ecc3bd9a4ce058b7e72a8a502737ca6be24407d615ea889708e27d396660b799de49f32db61d20fbcba470979c44ce398d9f942090337303b0351ab521e94421b3c64a3850543d062d6af95214975ace838d41bafbeaef5be62b98311e1e0d8feebefa36e264f2e90054d12dc280814f8831c48083207917dccdbb}
\pessHexLine{91a43d3528f6b55765ab05953aef4019ca5a8ab2f72deea8800b01cc04b25fbb7db01b8703d531fe7a680d68919b4e50d03960794cef744fdbfa18723c0110fcbcd517b674dafad7a02b0cac354906da61ce2708dd715cc56d5207a3b7c61f1994a77010c69f8dc6472821339012f9c9a5d64af94fd22f2b39efe7ec76d52564d90a3817ec41e997ac34de8e9291f127307134828df276f80c47c2dd67dfc876}
\pessHexLine{a2f36482ae025b598c9ceb1b78c532d690e9b274bd0a797b5c45200536fc4c08612c93bb0b036f30248f69040db2faa506bd600ca490da86e1881ec6d4b64acda21ac85b53bb0299c581d60bb15ae52b4ecb7e41f4f6c78fc133a4116e9df56e740aae217c5f36c43e26744350a0b1df289fa83c670ff1d5534aca99e860a906dd0ed7e0e0a6b7de7c5bf86dc39ed7fe7bdeb626925eaacca7559da799729eae}
\pessHexLine{45990c425be2717e02cab0b95a944cc121478cf1ddb4909c55441084ee750e53efa32151b041db82f0e17cc8f16113d2df6b5bcb1b3f40d9103d1d6266f22bd96af5b48020d0a0a4bf33f197e970cb98960c83276cfcda071862f46cc3879d18b0ee364bdd9a94d2fb30189814a51ffc922c95aaa36ae196905b0a9cc354d2b24ccc5b85681f0a8af07147d1eb08c1b27580d038ee0606c1101b92319a0b98cd}
\pessHexLine{8255277953c8152d5c616614168f43d470d8671d145302aee8c795d141bc4ff91b15b651056d05b7fa47bdc613fcb5e8dc08c9d9befff282a4ae5fea291eafde240bb7da06f34c00104a06cd65ae97e41659a69d933bd10d9ae49cdb645fcfb4748f8c58e913257f51e836b95087dca717d5a222a3e412d3f3687bbf82d7d2c94aeb44c29da4b8f78cfa0b59084d77092bb493fe331c53c1d29461f2ff3fa7ba}
\pessHexLine{f3a763efc3d799ebba60c50ff489ebf325befbec4fb45c0de9fbef24aa4c4e2bb9223cb83769cd08cdf06a7072b4232fdc551f3939871d7af64ece6e7f37fd934fd0ffdd19bad6727f13c4a2c3ccbeeacdd96d7de128dae207fc6e36446b766a7105180db75ab336bcfd8da0bf1227bd25fdca7b16894161414b32dfff335c0a369a7ed67bb5c1dbf75df5f91692f605bc6ff78f95bd79bb495d1b8d28d226e7}
\pessHexLine{bf07feebf16f504b030414000000080000002100e2b28fe0700400001c0a000023000000416e616c797369732f515241434d4661724f726967696e616c436865636b2e6c65616ea556cd6edb4610bef3292697808c6826127a288caa8113d848511771e3de04d5589323716b7257de5d4a627f6e45e11c5bb4e8313d1468fb1c7d133d496777a915edc8f1a1075bdcddd9f9f9e69b8fe4f5422a03478255ade6}
\pessHexLine{3afbf2cdd1cb2f4e987ad38888fbb3575c1ba978ceaaec3361708eea15b2a2e202cf14af996aa3e8e9c12338e50615ab80fed79cdcc112159fd135c3a5003903060b2517526301e46e6e6d0eb828700d4ce815aa2c3a6679096e8b6c6aac2f51e9922fe0ba41d582cec90e98815a6a03a6c4e086ee2c1a03158ab9293338781a0956a35eb01ce1ecf8fc3c54f5babbf0b2c4fc2a8ae40205f42a86aebe73a39a}
\pessHexLine{dc340ae19e82dd45ebf94c4939dbc212454ba638bbac10be1370089b1f7ffb0162464f275c8080cd4fbfd8bd248a168a2f994128700635d35710afbd954603b1b34e12da3925e8e18594151c8e2370cb4cce4e04cc28590ee34fc943ce0b84986f6e6ed63dcf048f54583bef175c7c83b9e14bb4411a91db8e50d2dbcdd8a7200ec72eea182e5b0ac6855112d6d04289b4c4b5014ebf25a31b68ad7229e6ea48}
\pessHexLine{cd21b6d954b7d2a5ccaa09cf96ac9a3e4fbc034d746230b1b15257c81ccd7185f5f30b5b51ca33ae4fcd141acdc51cf09e4ac86143e8d601dd55876e1dd0a5746eedd97ca82aca8072c08a6ac6e2bca921dea1b94afaab5932dedcfc0c3c053e8319c14c19900d3d60a5119ef5102a1a8725455a7153d2d6f7f02d126a54be2d1726bd805377ac9b3c27735e5a1bb58249887b618fd23bcbdefd9497295595e9}
\pessHexLine{a6be68045f3a83e9fb385d61dbc1b49f540e8898bc7c8e6dbf6c967444582749361c7b178c08b02dd766ebaf79ffa96be5ae2dd3aec930e996240b07e0460d0a0ac38978ae8b34c4a2b0f972056625895a8c4e74736913a5083a83af68ba5955c91513394633a9ac7610da961b76f20ba4aa3a67e4b76a0ad4eec02bc19240a33b8ac6d6c5b2d2119104a115982e90758a4b2b2cb994aa205930e8b4c30e6510}
\pessHexLine{b14378bd702d8e8f9c4811868e55efeffefbbba59f6bb290026d7f63fb900e13df7959db96a46d4247ae091565b1d6165f8f7bd86c779b6dd8747b7bdbb6d6c1c8dc6bd4ee8cf0da5ae175c3aa17dc689b43771a13e31fe1753684c78f83b4686283c986899f835e196e1c5c89ee32c0e88978128bc128198881ce4603437fe46d34f8889469cbcf2db481a42d81bc83b1e3676800a3046cc875eb6869335cb7}
\pessHexLine{d970f3f60ffa19c1e6e62f08546dfbbcb5a7bb8c294a4877a7712a679a884387767e61f3ee6f2a6cf3ee9f9ece75bd19fb6e50ef7fa5456b3d90b5153e37c97764b64c8338da13efd1cfc6b6b034cc691a3ab15d4ff7a0b5928a34dabf29f7b1721f72de3ac9469bb77f7e6c3b334cbe1e85e27ded9dc7a05f1d779dafbc64628e30ec5f77070e9c92d278f6c92daf40af774e0870e3794bc8cfd98efd8473e7}
\pessHexLine{f903c077deb515af8764ca1646f1bbe0fe0de35f209d5079d4f6deee856a1f08d5feaf506d2f14baaa76a3b74de68140eead19de8d812e3ee45d172e5ae1d82645d5ee28377527823e64e83385da1d2149e307be8ffe03504b030414000000080000002100e0eeae91a4040000270b000022000000416e616c797369732f515241434d4661724f726967696e616c4c6966742e6c65616ead56c96ee43610bdeb}
\pessHexLine{2b6a0e0124bb2d4f7b9c8b91cec02bc68827d3b10de460180d76abba9b63895448aa9704b90501720d10e407f227f9137f49aa284ab6343301b2d8b045b28ab5bcda288b521b07c74ae45b2b6dfacdf5f1e9db0b61c64bdace441ec99ae18db44e1b3e492f95c3059a53a132990987d738d32b34db4fb35eaab272df6af3d0b0b4ea2ea4920e8fa7984ba1c63adf2a5d48d21aedefbd80535dd1fd0c72397752}
\pessHexLine{2d40cf414081c256864ecb602114c23e80d3209d05d2bb90241c24ab8c249938433b00832263116e8950a2292a279cd48aee3a34a4507e4f12a75b4ff757c1929d29eced474a14684b3143189fdfdcb400bd0b9aaec8b828d2252a6848570440bd39d56a66d0e1ad98e608018d37644b2e15de3853cd1cf9d210bec26db31c3fd958cbee83ce68421f5ef8249c16dd4497c1e50d5960dc140501367cf5927fa2}
\pessHexLine{68250807b6f2070547f0f8d36f3f422c68452241c1e3cfbff259124519ce5b942f55861b8865c396b4fc47a308208ee3be856969b014e4b2485254ce48b477325d89fcfe759216a284b1d1596a5596a40b746720a38842a20d165da513fc8e7475ed10a3dbaacc31e5c851a21c8d28a064c5bc52b8712409a052739d67dd6b746cd67017ec9a04a3eee9782956084b76ce5bf8457c6c8cd8a67a7ea12026a9f0}
\pessHexLine{1e465f32487147effb64d0db27496a29c15a8b002cd58100adf22ddcd5529961c2a2efa1b29ca93295f6ca45356f87958039cfb1784d184cc29acc1c74885ed4e09d8f38e33ab1bac066cfc8fa83fb282a8d5c513a018775ca15143b72f8562c2842106f68ed63470e4b63dd49ae670fe493231ac54450ba91a9bc4fbc5f6d2ac433cd4126429ac9029525bd9c1d275ae721397c99bde5da9dd0ef260979f0a2}
\pessHexLine{4e31139acabfb687387d1dc62133fffc9d13b8d61d8443bc46b958b2d31c2bea00a48358e35e5ed1c94a5a49c531ce85e2bd6353e97f69a8388d232b3d76a4981c794ad9c689097157f81f5ca9c16d31a9f5a4c3d469f28e6a7bf4bcf5a4dc2f6b9e36e542e63712ba69d5af2c4e7edc88996b550607c43f0322499d11ca8299530712d3a9c195efe5e76a8539f1431c5a4d5287e570b813abdd61b27bb81bfb}
\pessHexLine{c54e7cb043df8364f755b2ebd7fc1d1ed282ce3ea7cfe147c05e7327fcbfb13e78fce58f8eedaac5b686aa41ca6b4fd327bbf8d6644aa32ca304e30aa8571d615d519e992af8336f0aa3d234e75a4e03d107a78c57ffb006cf4b22b73ea007407ba71eddded96198726754cd7822c3e2385f50fab8657125d6ed00bcae5414299a7dba20d0fd54b138f3c38c06fb1ec5c20f5af2b5e2f9dd4c74c79378e049b3}
\pessHexLine{30fadb30f000b74c8a3a23fbf92ca7d1080bb942cf0696c676dbe9f7a4af645d39b2c74f75ee31cd0be296c57532867a07b913d7fd12e26365d7d42e5412123547076bcb51eba65320694fea2456a0644c58db3447b570cbfde1cbe686378c899d6743f3083b33629d1246655e595eb372529241fcb570d46057138a92c57ccead3474e28cf8fc032ae4b95b1ab44b6e02bc271e9a0aec64501d3fcd8a7ab86d}
\pessHexLine{fc70ebd5413a7cde75067deac1732a8dbda722e840cdc3bb8b763712246cd47f87a6ae21f57b5af7eec7ef75fb5db72dd3104495f1dfdf3cf0fe02504b030414000000080000002100d5f74dd7330500004d0e000023000000416e616c797369732f515241434d4661724f726967696e616c53657475702e6c65616eb557cb6edb4614ddeb2b6e1705484b662cd94101a52ee0da3112f4e5c645b3081262488e}
\pessHexLine{a48147437666244528ba2b0a745bb4eb6cb268bfa0fb7e8abfa4f7ce837ad9ae10a0412291c37bcf7d9d7ba88869536b0b678ac9a51126fbf6c5d9f957974c9f55acb162ce3bc21b3c13c6d65a944c66cf95e563aecf99aa44c52cbf2e27bc9ac9074c9fab66665fd6fa269ab4e12e8512969f155c0aa6ae6ab954f55430d9e93c3afc08ceeb19fa57806063811e878270a012a661b69c8050b6063be130621a}
\pessHexLine{4cc802302d10d6c05c1851605665cc1324266632f80e3d0c6681c81e50183013a6f1bee076c1b972a018c6325572b0dc5842edd0296140592b63f5acb4a256191c3eea2836e598141a5f3dbdbe6e9bf84d48fc9adb59d3e9d40d42c7672f66abeb2f0934f4eada01cf348f075ff065bcbce27a3ab38cc27ab0ed51508f61bbe9f1e0196795148ab7113cc6b964c6d0b4e23993675ad8c9945b51c2bd0332dce6}
\pessHexLine{7543a9c094bd456c6d0bceb0effde323fad3e9cc99160c27003f2a18c2edcf7ffc0409c32b840405b7bffc46672922b515bb3ec162c2313770531dc2e7752df1c6cd0e6f5dab12f7e9bc011654a2c327d61cc245a447ede718d94374a136b483ed3916083506fe9695562ed1a3e4199c7528b2a706022818730c4d50652064a0d6612399727c5b71acd1bc619ab5cca8f8289cf14b578faf71784a35711b8938}
\pessHexLine{3cdd195b16dc8005d3e24e2b8d530d28c1ee82ec2a3e172e0b48eca2069542111ebbb69241292a0e49920cde242707897af4384d87d453fc789fdefefafe229b3339e369f0c3fd2a6f0cb9fa681935be7b9195b5b1dd9303d5ed1fa1a518b900d437bcf39eae4de8376537fc8aae8bf691ae170e9249f9928bf1041b5d38fbacef6c6edffd89ece03db2cbfa3d9f43d7190cbaee7070fbee2f34e5d270b21e31}
\pessHexLine{bce8bd7a1d4ce921ed6dadf9b4158ebcacb5e6a585a18b91accd87a519a67f4a3191a1bfc3fddd69e5215984c493304b9652bbb1a86289f83335aa65b5c6013cab0cea20b24d92815ec02b33a917f78c36b99f17e9e95da161a4eb6998d10b44c8f90fc07aaed29614b99b6cafc0bdd0cb3c96f21a8d4c2385854f9f7c0694638e7359f5cfed60dbbcc4efe7077728bdbbfd2ec869b292f3349bb2069275ad74}
\pessHexLine{4684129b3c61737c0b4836c684fe9bd8c9ee7224ab7e216e1a98ef7910838451ad37b6b74747c1cb4bc80b9d72873a724c688900af566de851253d945d674918e584a931d6b4b6269b1943d22ed776297dfc7b9a07a2b566b9697849cdedf7362b5a85f02599d79b69c6c1f4022fbff75a78c9a6422e7179e8abe7868463cbf11ff9eb11d2881585e6733024804fd59c4b7cfd4012de0da997c4c738af6e3f45}
\pessHexLine{3521455107c931094b3f0d02d3f58c593bef1f1d79973703fc08cf3ff1475d8f959cf4c3fd49da3d0e978374c5ebd0f99c042d2f50e32be2f5262de91952673379b549406a249d24eb80e46c35533431da72aa3093f578d09689b01b6547b639cc09017ecdac73c925cf0d9723f0da3ac6df21639dc6f0c8c50de5cf4999ef6178f489d2bccb8b4134d995685fd7fe04dc47059deee0f73f7fb7647f40f8fcbb}
\pessHexLine{678f3d5e7b39796ec003890eba1fba60039c61beb6eb34305655342ffc82e4e1fb5c53c4bb4f63d25b088e6a583ee685d5a196f68f5237ccd4cdeb7f6d645beb2641f7ab679f4ad61a3989bb532c23873656f009d4533e666bcbec1efb2da6df55f8fbd15f6d6e6edc5b1fc559e7f5e86317199731fe74f538b4995b2727db07ce73f38c446a1bc829d9f66194b5bddc9de0ede4b7a57e3bcfbb7794e47471d7}
\pessHexLine{d28be4ee39292647697ce07f38ff02504b03041400000008000000210021878ae3bf030000260800001e000000416e616c797369732f515241434d466172506879736963616c2e6c65616e9555cd6edc3610beeb29a637c95defdaebe6b2e816709c0628eaa69b383d05ce82964612518a54496a7fd206e8a1289a6b801e7bcb314f9147f1937486faa9bab183f660839ae1cc7cdf37c35959d5c67a38d742ed}
\pessHexLine{9d74d3a7cfce2fbebb303ab5e87155922d15ea9115db48de75f3b1b0cf1a1d45b3e3cfe052e61e7c8950a1708dc50cd22e0f649400bc01636521290148edb1407baca4f3b0955ea373e8a6703c8bb4a8d0d52245587d7d753594e9b14491a951436fbee4042328703f8110f708b5c387b23b9cab8220f9b2ba247c2b6b6ec48d644832a50cde1a054f1ba17d53fda0656e6c7565d4066d9be99b96c295b74dea}
\pessHexLine{896e6ff816f7fd7185b66abcf0d290449a3099aaa6ef1b85e0306dcd1b6165b0fcac6101b7bffdf91a6241a7c78451c3edef6fd9964451863978baaa20f6e47e2e0a10091d1879fc7dcdc9203ed76e8b1674429e6504a090d47574865c5ae71f2a93fe08027ce732c165b112524b5d8c3c193bb66eaa5017be9c9d9ef4118d2706eca40ed7aa71ac2c97a05419c44f849f6672b356b876a87258c33a8198bb7f}
\pessHexLine{611aedb9007dfbd2a22b8dcac23765ae44cd34bae41d9b295921cea9a53b587e05f1b8e353c5b346d1b09b9e4eeef3cc938484a3893444b1156f8d3f1de8d76a4a01cbd1144d072b53bdd9134647f30f46ab3dbc08cec94800ca3af928fa9a826caedace59ac51787a12ffb57914e1ed3ef8072c24ddd9c9d1aa556de0d5a7fe98da50f490ddd87117c1de3fb92b68d20b791d45b5951bc1ef9b282a636aa6c4}
\pessHexLine{0f32ee30f0f8dec3912afe022faeb9b5b9908a6e058b5f2cbc6323d1d321740c96140865bc4b78e71cc3f3f1baa9bbd7def554ba20a2e4509dc1463a49a979410d6b886df4f62297969835f4080df1a001a210a979167919b46b2974b1d19f6e5a0027201ef28971a31acd3d5a8434e2df0d61cbd08946e7fc386ca3e1e012390bd4688592af68870c5596de914beaac095b85f4e1a55a0645b554ac278f227f}
\pessHexLine{d24e2611f8862cc94e3680b414bac04f4b2e58f4e53adcb7db7f6684675f96d7ad9dc77d4cd7d1aba799dfed89f5a014c4526f8801ed18f8f0be3d09d8ed49c190250e6a24d32dcaa2a45972a642762f4f06850280202717c69d48fda1545d6d4e0c5dbd036c4d9ad2af0ec4b5359574c8bbc0787e699f9f7e397fa993164c2e2c79e278fe32fee228d6b30749b2e08d4cffde25b76fde65342142d3af55dce2}
\pessHexLine{750cd806f1926ece294bda7893e7bce0fff81586473a81b3f9515a4a16f7e8157a019a3252a550a697634ea5fe4a6667e41a30b712fd3f3dba58013d61a6d6028b22d419ffddf39bfb37504b030414000000080000002100540ee782a90900002a20000022000000416e616c797369732f515241434d466172506879736963616c576f726b2e6c65616ed5594b6f1cc711becfafe8dc6676a595444517da0c20}
\pessHexLine{71c5c4b01591bb0c7230e445ef4cef4e83f34a4f0f1f0a02d8461024b925408eb904fe65fc25f9aa1ff3d897a8d8801c092277bbababebf955554be655a9347b59f0ecae96f5e462f6f2f4cd6959c44a6831175cc5e9ef4b7515c85d74675c5d2ac9b38314e729bec63c0b82278f7fc17ecbb5bc16ac369cd90d0eb2a451b25833ce94e0712a12b6e2eab1126b990ba6f99a69ba62c25e954d91d48c2b11e058}
\pessHexLine{ad1f575ca78c170993459c3589603ccb5855d6b55c66b821256912c56f6a43b42c419d95b8c8de2dea097bfc2428782eea8ac7829dbf9ecfb784369a0565250a56c7f895b05772fdb6128a6bc86037b64cd1aecc9a6ef72b596bb6cfba1d1fbf79c94909b334850ebb4e9ef2ca4940a29fabb25c4da632d6b22cb8ba635f145aac859a6bd5c4ba51c22f7c29dabd73a1f246733a1104b5d08bb2a2cf2ce7b7bf}
\pessHexLine{c1157a29b8aed9d18ba7f467836026e2a9a860d3e7d80e8202a29579056ec6f822b64caf398c422b7f2cd831bbfff3bffec4428e4f67b26005bbffcb3f692d62a1c6da257ccda3ee48585e6175c9335ec422b914b05f58c9eb52235434ce24e6f7096e165110f0e552896b76ca8e4f981502bbacbcf21be47a588cb613a9201f7d09df385ea78e3a9af02451a2aee7f23d24789595f195fdd8dd4ce2a6a049cb}
\pessHexLine{cc8ae0afa060735798e89bbaefe1d1374ed89654739939d20a862e8432847bc4308c11fe5e732ff5b9fbbd214e50b73eb7917229e32b014f865376c166ecd2ba226237a94036316710e796292d98b4b1df2f8d9be8d305769cb46e6fd6dadd5f018536eef486779a396dec02c9ee2c31dc6e9525d478cc2e53c16cd22f15a221653111408c38e56a2d6aa641e04513d74809a85698d5522592f221a8795e5168}
\pessHexLine{c6bc6029072864c09be48ead08577057c5a59a989b72c16b182f61b8eb8a554a80b3491202928050a6702856360ac8a1c42ab3016fe0c9e351c29013100b2259c83180938895fbfa1a729281a44d46b0a965d20898b6170773a135d0b18e607bc642a784b13ef291855f14c8b9615e948d062361038e2c6c3c4109e65ce24d6da2001e03eb0c04366be0407fbb5bf7d171622c4b120fc0686ab6cf6104793b99}
\pessHexLine{9639475c1856d16e42d85e4ce23211ee42a77e64d6ac967b8fd5820c0dcb0e8f6e0799d57962459f5ca3fa585d965c237aa0cafd5fffc1a48be28d907bd4eaf9d226e16e75e694e25bda3827eed5a6776a43197f722b419c2a262565d453a6cdc59387497c6ee9f7c9cc6c70ed157d707cb7f09ec5765a3b2d9cc84e09eb9eb171cad86d05264350601c3ce2d30e0c31ab0781240a7aa976c663d46b03cce6fb}
\pessHexLine{db6ba152643f0b6f64a253d35af4b2ce5ed06336a90987c7847f42cd0cf5d1feb3b51655bdb51e0480a352899c35855c952a5f508d8b494b5704d1bbe0f3d3cfb1866f2b4970caf0e5fe6f3f0cc561c7c63d8e8fc791f62a77063f4703f5ed36596179070629270823c5b082becc2809a116668daef744c654c70fb51dee35ac20821193fd28a37b6949dd1595b80d6626446d5739035cd713930a9639925b6a}
\pessHexLine{f1722932c98bdf396bdd8ab821ac9eacb91686ce705fc78831156c5ce32c37b03468d40dfb9a2c9637d90295fa1d9678556577c68c58202bd22f25d7a96e3749de8946512116e216ac0d3d68894fb95a20007072a5d982fa585bfade349996384d2d32d5b358282d5712995734f912d95faed8af55794d05c476c8cb3b4308f60db2cc890e86d95d51e66851513cd14a55fe00084d35ad510995e9a157c66cc3}
\pessHexLine{3ed9c7ae5d5c884f5ebb822eb05c02b8f0de14c95d6b3921269d952cf5c104395414a7b4368425b773615acc0e9adcf2cc36a67d8c723b671d2e0de4f0d96751f2dc81c3d467eb7ba1ca45a6296e32bd51f064fd95f6c71daefaf3b383e73d3ef719902efef485358e4f928b56d17ec3fb192b73b1e62d7a247428b4a22d4cf00dca376cb955ae7b4a6f6b36a122f5accd2484560f519d0fa73d0e216518bfb5}
\pessHexLine{a9359944512b1945f0ee262032321badfa22fba0bad859975b536d6d3e54ec8b8ec5406ab4ed913dd96a63b0c5a8d3e9632a66e89cb84b6e970cb31df5b81f283ba2e121d2cffa3cc2a1a01fd400d376fc3f27f57474360ea9a75bec6dea2e4667d178363ab30d2ffd1982350b37be236e430b5593bac94d616c72d4650cf512087df22b8a1f493095568623d6f0af2b585045e615a60060ffd73d4ea834b57e}
\pessHexLine{e41662ae92054c794d0bfaae12760518fca8a8a92e883f507978e73862e029d682197d871a8e42afe14938dddabc18cfa2d1d9b6585e675cf1a8ad68755dc6ef6cf9795bd0730ca628b9c61895c111c0ecfa911db8dc2309a34a6a5f59dce894c377be272d576664f28f3bbeaa3069e7337ae1a1a16949b08c7daecd72ce8ba68e95acc0e7b6c2885fe89d75c8ed21e8158a5b4de545971a32f1f1b3cf8fbe29}
\pessHexLine{5ced211d509b6812ffe5282c9ebc88a2636abaf0e38708f193c85ad333037a1341518920ad91fa244fc48ac87141e350ae5660f4fc6814a7922c3b7a2f3467055880b5e1fbc98b62f8d109042bfc3beadab5d096c8ae1899fd51b8a346d91da8feec19cc6abe3d79f1341af6986957e07ce3f010a9fc71d3b7db811f1d5557bdbdc7c9b7ce33a668b640b260d0c96b331078af2aaebc99e66c9197c922e6c0d0}
\pessHexLine{b4cf6e8f75b66c70f816676a4ab7aeff2bcaa2106b878b8a8590047da0446f2bf55db489318c9e4ddb0798b910c939bd88626fab27361b1b8328e82730e15af17c38a6d8b14924ddd0f47c14f62238e368a8ebf17380ca81de7bc76da6ed1fde451073eade72a8fd3488902a21ba87dcf635c63f2d8a04f883f6232b6fb04ade42f37b170c01a6072f13639bc13b8e124d4d108448744f39f4126dde81db471a}
\pessHexLine{bbe1872b30055cbaa71017ae86ed7167f9763afdb9bce8546d307cc0eb819ff5fbce6c6a8e4a5331a33a6aff783f89b50bd1f4de0d7611f62c47d41f8d54dd106dddf3732c0096f4ff24602ccf41ac3b3fec55e0a34a49d843921e028e3fb6c61c2a3214eaaf4de77b643637093f30ca7d204bccb1f6b9043bf7df7f6b2edb71044eed77dd3e7386a7bf7be0e936a986c7bf7fe0f161aab5b598fae39f32d71f}
\pessHexLine{9eed888aad60e875cbe48ab9d1cdc8ff63cb8c7d010d7a3df30202a092fde4dc7dbbe13b84f9187ffd947d60bef0b1e4a222f2fe6d997595de8ddbf3cf6ccd77be6c2b63afbdf270e8ccbba3477a50cf05268813729949ac99e0d9046b24baaaca1bd39a1434fc154d1eed6854dc786df16e0f0680f99e9d91b9b4eb8bfccda62fdab88c44edcdf384f19f26bc7d3939a4d89ef65276cf8e7d24a6e7e6a64e2d}
\pessHexLine{11e622a877fff7ffb46f87613fb6d2da0dd7c6e8511b1b6ee6c614690ce753e1245c8c17b0b30d283462a248e8df81ff05ff2f504b0304140000000800000021009f1516f4760600005a18000020000000416e616c797369732f515241434d466172506f6c796e6f6d69616c2e6c65616eb5584b8fdb3610befb57b087a2929838b62c3bde002990a6c92929b6d9147b5b8396284b882c0912bd8f14057a288a}
\pessHexLine{f65aa0e75c7a68ffd6fe920ea9872972e4360872302c718633df0ce745a5fbb2a8047996b3ecae4eebe9f76f9e3d7ffd92551761c2a343c62f8beadd2435985ea6792af8b32dcf52969f17d95d5eec53964d268f1e7e418eef24cc8afa5071121715e1d7bcba23fcb6ccd23015242c781cc313cf05497322124eca048487b02d66d5645bb13c4cbeaa8948f79cb03c2275c9422e198b8aefa7e4e1a349cef6bc}
\pessHexLine{593d7f7171d143d7011525cfc9085cd26d78cd058b9860d2d67ef1420a1eaee82e518215e57991871517fc82b32a4c14715256e935133d5ab22ff282fc18931d7942ee7ff993dcfffa87fcff893809ac7c531cf2884764e712274e452d997efb99e40f6292dffffed78ee4aec61593274fc9f66e4248b1150c7c77ffe1efe70fa207212bef3ffc238909d0f82d0b45478a0f39c9c9d3af5bf1b93b15e0de9a38}
\pessHexLine{b007de609b0db94edf7309f914e058c7e5685aa40a2900e84f018c323fd138be6342d137199feecb8a387221131b71536ccae26653f32c26d3a9eb22ae64b7e9feb01ff1663c44e724bba17f31b820b1814c1ce96a1db3c3a28880d0441d0d6cd8b41b00780b9a6f806753a5bb4448c483d58cc762c48cf710739b6d8be588aa8bb557692da692a701a3183745fc25590557bee7f8de35ab52b6053d8a44e7ee}
\pessHexLine{953f9974c26fd248249b9255902082579afc4b153cbdb4f96c36f39c395d788e291044da7aa4259d92ed217cc705aae5ad891aa4359a569e810d94e0ca31edb61b1356e3861e8fb7cbcf6f795ef3a9dcf0aaa821f673504240477fe21adc350a09f3fcc0ef05d4b884b30845742ee3cc5434f303cf191a417d972e7ce92ec355a0def4395da37c6624d871a6d65fe4d73c834266a25acfe8d2144a57b64b5c8a}
\pessHexLine{205a5a7c814b03c36b4780b5e0658d0054eb1ac0a1d3302cab0060fb26eea326912aa4b6aa8630e68ca50fd96168b3b450cb0dbe6707c3114b25c560663784312cce02130b0e5699e504b3b31542bff25d4f2f37706c4b946f41d77686c5aa796e76b056ff9f7e0080099285831efc439ec248b07f71cbc383488b7c2aa5ab3d4d21b612124a44022e75e6f08327998c74bdf2da47305026cddaa5737fa61621}
\pessHexLine{8366a3a66c650ffc5c9680f05386b4e046ada00dc37cd59a11d85640e77eb781692aff242b54a38156955ef33720b09e2a8906f466cc48d83527cdf9c3d2201e8e93c6d14445a1805e4b72351a6159ae088334ef354a3b9546dde0611223dad52e192a83ca27c34339027244f6219f0eea8eea75c30d4db537b9e8e26c419df97266b22f64c4e9ddb1e63c420de6116e6e8236af9caedc61f5334ad1eaa4bbb0}
\pessHexLine{f359788d13cc12b6703d250319051398fe11638c689223b2e49423f054ed792e87fc939d161f3ba0273ec6db8db90639bfc638e78fbb03b7690bdb4271e4386561374abc95ecca4cb57160e6d158e25cda7914a5fb91839e9f3ee87927a12ef6fc9be696808cde97fae8dd0cf166476ce5941f6327386ccf5f4220c14d4e9968800d2023c034e5fab33e243f4643c5a2f450eb2a744577ea3095d43029d290e3}
\pessHexLine{e643caca3d1483e87b1220fc9428332bfcb522af25038597564b6fd5ba7f6a29bd91c5cd479959dc9c57bc1cda398c16854f4b112c5b65c75f2ac4f35913e8b2b6a9056c48a50a3c144198ce16b48b20da9dd8da75d1d91ca91e4e4941b97fb59851f958dcc897b3de3918d68668e5ee52ab9661c66a75f74772b0a8a23467d51d3e0cfadea03a416b1de432d23e790812d1d94b519a93c16b7456ec6a6bc3ab}
\pessHexLine{6287435b51b3c4dac508f1305acf02abf2cd3c8986fad8b88d8ce58b33cddbac14870aab772d656cfe347ce78d862672cd535182547bbd2fdb92ac0d561841a1d7ee3b35dea9e4f2985190478e3f430776aa8fcdd4ba8cf6972c486cf51d0abb6875b4cfd3f5e53ca18f656ab64d3a6a332d99646b866ada01dc42f97f57b273c9a62a593fe9fac4195e2765311bdedfd0c2e67fd224b60c8e2d358e0f350cdf}
\pessHexLine{287a394a1bf0e4b416180eeed9f4912ee8d3b3fbead4f8dbe95e5b07f7ef8d137b40d8879fa63c853ccbb01aa4a8a3d73ffc0eee7a81b5eeb735fa6472a15f63e667c8f5d6568b27b47f2a9de9187e59078fc569c4336a7dcc338187b815ad8ddef0eaadd70e01ac580352eba36762b52e506b1458aa57250340ebb0e1a237bc3051fd324107366a95affd3a8d55bf96346a8375283025cc907ae87a031f4d26}
\pessHexLine{1cd27fecdbfbbf504b03041400000008000000210012acf5367b0b0000b920000019000000416e616c797369732f515241434d46617252756e2e6c65616edd595b6f1bc7157ee7af983e7529d39444c72d2a4b2924274682448d12b97d31e4c5903be44eb3dc5dcfcc4aa212034111144e1f8b5e9e8a144580b640dfdbe7f4bd3f82bfa4df99999ddde5cdea6b6dd82467cf9c3997efdc66e5bc2c9461a739cf}
\pessHexLine{165aeae1a79f9d3e3d7fc6d5c7529b5e6fffe10fd8f354b029574ce646cc846263c5f349ca8c924233712dd4825d4b2dc79960999c1a91e0439ba1dd57aa622eb5487aba5265566926359b14f3b222b2291e3269342b8bb2cab89145ce789e30838d859233099998967762502ff7b2a228594e87322334b6dea412b2d0812ce510272faa598a23322c819f1eb287fbbd9ccf852ef944b08bf72f2f838a9f5579}
\pessHexLine{af579422677a828f849dc9d927a550dc144abb07ef895c8b33e9bf9c6633c865d2f9c7fc865da862ccc7928e9693a7456e5491b14f2b9e9b6afef35c4e0b35bf2c3248ea38d943413651c288e79cacd559ba28b2450e63f1ec3d05ee1d3758061f3af35f1a554d4ca544bdf09158d45f2f849a57c61ab2d7d3c2c445698d3ae7b71f08aecc587098ecf0f101fde9f5721c6d7d61a5d162e2365e7325edca1739}
\pessHexLine{3b62cbaf7fff9a451cdf9ec10c395bfefab7b4d6eff5f878acc43590a36fe08ec813f7d9d10991e27816d92d7df6ef3faeacf47a8998b26b9ec98445b70becf45c72bbfd76313c5c7ef3677c8cd8f2cd5f89b0128cdbf593d68f5110e29c45065c9ef319e396c54503a9682a9536675931f91cdb4c9f454accb9cc653eb3bf6b1e17ab3c0a382f153c793b07abce24955d0e640ee2f3cec14f7eb4175d58d297}
\pessHexLine{230aaa87eca90072b0bd985ab82bf1aa920a10ace34491ec8326566e00bba23208425d92a3e8e47cd10b400765951b8b7692c5a44ae8b4c892cd1245d1b997e6e1617f3fba1386b37c6ff432ef3f3874ca2400e15362b999410dcfb32a990933246acd22b280b38fe3d8678053a9e43537821157c51309e556ecbc6ade6126f29949f70f0f9c2cc83448045d392802a34f1cbca3001e62d7632c03d2200f5877}
\pessHexLine{39fb47857dd471a17f92d8074ec8167d65e084a0761db197ce5514aed600742458c3e43fe33089bc8e33116b914d59cce23e783116356675766afc6471c410aa25a9e68ff41a0eb10a2b5539bb6527efb2a89d1c8694736937bb1d1e0eb63d19f5fb40299056406d67d058438e2e3e5643311a03fc47ecfb7fb848a59883859d26ce29d65d3742ce5208ab8bb920929303b2d57801425e96d982948a1d517c27}
\pessHexLine{541117d3585725d51d9048ca9cac6029be4fb8464d292cdaf1f34b8614254865f7c0add963eeb06a0549f9b560e215c4dc6296bbad66b983594e48e513e6ed4cac8732ffa53da9967ea7d39d152db55324bdb33fc42d9f1846f68b20dcf20fffb2b5d1dbdc8b4502801e5f5212a50995da4f244e4cc6d3d56422b4665f9cb23372d7a214afd90be452836fecf4aaf97e86efef89894c2883bfff0abf9dbbca95}
\pessHexLine{983945ac4453f2b6cde867b55feb93220fc4b283c129769d049a32b859ddb01780f10d6bd38292205be090fa507265311c4bc25d80b3f52764b90573cb8dd13e718bc0b33f6a501c3f7997a969460a39ebe214c7386e24dacc361a2fd048cccb0d362e514a631f10b5eeed4cd3b54a837a76629fb49eed4e0e6fad21ccff899afcd3df9c4ade9646fac12f0929cd8a1c287e61456f8cb7862d705eb74e601c8f}
\pessHexLine{09b95ddb44cf7cc977104b2906ebbab2fce6bb677bedc2529bf2e0b823acadef9d15da6957dbbc3a141dbe41579b0812348073c87170dc90380a56e553da4feb4fd0716a69e4b5346167495501fbc2a9dd6de7ad8e62d3f60ce0c706725766e27995c5e435b26db7d83a09eb5da89754ff82934d2ca7d3d8317094fde1bc44736583abc5e7b86b5c1214fe9c717285125389acb9fcf66f8df8c17e6dd9073f8d}
\pessHexLine{19fe2dbffd3b767dffcf355aeb2fcb76c7730a7d929f5446b732bf6aedb29d0e8d01a18d69fca8614a3da511c2f63f842e0a0548feaa42b5310b860eda8f1786cf6c67b38e4ad848136db739f8ff46ce06376c728277c16a44a7eb6deac1b16fdcba82d3e24568823ba25bc79eb24a8b29806aa7afb910c6f912d9051eb41de40f35cbabb95072828509c631a390f28c76c3a1c6a882d1705299628a8e5360ca}
\pessHexLine{4186b1d90ac582583573254e28b9c21c6784d25d306ccbddbef01554fa462fa377f6a27cff71bf0f4c9c371937aa1bee2e6ab6e6f29afc6de9bc9bfbdc515ed123f668b4e72dbee7a8702224b4e2d5fdd5e3a3e5d77f426ffee3d19e9b1c40b3a90c75407c5e63f17cdd9d3b70588c0d44a78cf19fdfe1c1004db79c4833a0e812480fc468ad12d001713daf8428a252b7793e0815240d638215971c640f62ce}
\pessHexLine{3e35ab3ce36a26a0cd63689e073d193e8071f45adc7769ee60790d5258b06e3e43e272d181e783b2b8b1fde715e3a639cc33b8bbf0a6731e796be8d7c1af8aa41d427bcdf63a2049c996d27450b31ff5b9d00ee4161751970f79fdd0cb42b59c3771ceb52e26578841825c4b9b5a6fd718bbfb90a355878c2d700977918dadd6d8d5b2b4ab516ad7761f555d736da27ed27288ebab53358413f396312000c5e1}
\pessHexLine{e671f0c14a84f9e5935d0a306f34d701357c0781d5c08d0476630cb99082bc4d434306b0cdd4a99ab116298bec0fc33f177e579c280039da6c28a48720a54b061b82925089600890c54957ed35d7b7d96681908c8e903ea861506efe8203126afd094a87c7d1e8887ab33e75109e8735f247786a8d7029efc49ab14f462f37abd0b2aa97bd61d2f008c2b7cd4a561acc651e8b57901ac39743e5952f5ceb1d78}
\pessHexLine{d3a5be65f66a5ad7f0d76630e633984ba521761c0c3e1a84f6b90e1f5a188e8687fd356284e316f2437feda350b7a88eddfb82023b8c5ad8e7ad3c1e3d3af0897ebd66d747dc676497b91bd6b78ced41daed93bb6d2121615c22e30b752d743dad7705f6dcfb7eb5996dfb7003c4f292ec5267c3c0e5c6887b56bfa0d6c8d13f6a9375545db991700a9a9b2236a954896edaaa7a3b022ff500e5c6887989e1bd}
\pessHexLine{9ac764a9abfa61abfd8b0eac04c717eb85774b0f55a7573b01f8110fc1bcfcd55716840da52d2f3084bb41b4c7b8a02611ca4aa7312664827a9ec99cd3fdb4c72e22ac73fb662fcf8f6c1a639137370dff5ba06a2f5b5e5cd12c3de53203955d31474768f4b00877e6766bd7d0913dc6e80d38a62701c37a4594da97cb375f013d830e7cad988e3127d6bbae9c649e54f6269bd1eb817091243392d9ddd1204f}
\pessHexLine{3ca1ab04fb84da52b80cc43225129778bc7201f92eb9442b91681596e9164d9302490fab2b00dfa0793417347b98e59b37d0ae06f5babef63a0c18df12c7f6f1bdece01aa844ba2bff60061dcce012b9bb7ab1b91c1252dba50978242d71241b7e99ba028ef9b06b39c20c6576c0dad607361c7609a30d945ae08c04a47dd71b209fa52cd53ed5ea492a92cab64a1d10874b5f7b23e55f867c8080434088f0c2}
\pessHexLine{64e8a7898b8ca3d66247e4297fe1d69ff1b9cc16960a9cfa43843d9fa4ee2eab82156baba04d36436073b0637f4c264214109d8d55d46cf4074299058ddb617821ab06adba0584c0101ef1e0d63a4df92721a30527415eba33f01621ac7d71cbf6f7d92df8ed5038ba9fd9faaf49927b9be0be5c1b4ba91553d59d008ed483a0a4f30d7032b8acc674f139a4fb42c0b163ddda4871dd182261048bd6ed224d17}
\pessHexLine{0f0e837d7d975dd3d5257f879e7547784f557dd750e5bb9b041ffc6d811bc5b0bbcea3ff6bfdaf48862df9b3959ff94a0db703bf0d6ef8a3cca8b96276407b28737a53e1069041676a9f72f5d0bf2c0e7045e1ad544ed363f3eaca0ffbe1952f3297440d7629a6ac5fb3a210a2ec6602b58e8df61f75ee00ac3deabaefdf39530815861a850787c734853b03d09b6ce0206add08d83e19ff7d475d4602884164}
\pessHexLine{44a3b3912623299b69fb6c7d94a76a15c27670afc97e63af62dd1240d80ce406536b39f053b61fc5fdb50bafdfae93a1bb378a6b1d16352551f7a6849668f60e371a5e2737a1586653eb8e1a184d39b3dc5ac0b4f52b6e252b7bb9b2d25059150ddbdbd95449b6fccd5f2875f94ea6d7c36845ffd6dfdcff17504b03041400000008000000210016052680660a00002120000022000000416e616c797369732f}
\pessHexLine{515241434d4661725363686564756c65576f726b2e6c65616ecd59cb6e1cb915ddf757303b76abd596647b234709fc9030c16812c70f6461780aec2a76173155ac0a8bd5dd9ac900590481b30d9065309b019200f98a7c8abe24e792aca75ab20578900890d4c5e2e3f2de73cf7db4cacbc258f6548becaa52d5e2b7af9e3effea4298d7a588e5ef0af3cd64f2e0f067ec52ad2cb3a964658a69b1c898350a7f}
\pessHexLine{854e98b2152ba5394c55650b73c58cac8adac4b2c20253d4eb94164e9645ad1399e06d29adb2aad0955b5d18b556389d6d54a59699642b615815a732a933b960870f265ae4b22271d8cbf3d7af3b09c31c2f64514acd9a57afeaeef31b9293e6b4239790b37df84a5a91082b0633bacbbb6d5f485dc9672a7c789aad21b34df34bb17512bd3445b15abc50315d4a4001bfd256aea5796d4d1ddbdac866e04bd9}
\pessHexLine{be7b294d5e5b412b26934adaa828e933cbc5ee0b298c5d4a01ad9e3c3ea29fd18457327e214b9bb287783d99e842c7455e6237d25e2563bfe946e0e234f29d66a7ecfa4f7ffb9e71814f17b88766d77ffe2b8d4dc9ba87ec0d0c5ba584032ba11b89db4918a12ecb4cc18c826d95d5b2aa98ca73992861657605c3b1525415de030090e2d0c8cc5d88c5d258b5024aac64b670b0c9a5a8a089842d95b16922ae}
\pessHexLine{3c7e9c7d954ea027b591eca9b5322fedf3b450b03677c29c32e8b79c328e6b17861074eaa5a42bbcb92ae5946d21ad9c30f68770090e1c9698f69f7fd3c4a97bd30ac0d745d8017b66328131f0dc6ebe2ea013b15c1ab969c4812098f146ac9998b2d3b3b1944b91091dcbe40d09c54bb5292c3446bb27eeff190c244908be022c71fad92f5aa07de15d86a0b608b260891722912bb625547ed71eff3d3e3442}
\pessHexLine{d1bc604577c185bf7b44dbbb8fbf29c972d6bf6caf5f7cc3d2db248833d8939c3b2c75930fb001fdec5b5001aa717abe91daf61634335f06aa0853657221622c0d13c7fbb63eb788659675db758af01c707f6d1c7d4405ddc9dd29c3d3bd443fe5c9e33b070402938a28c5b1130f8eec40d8bc39d71b9981a5983e3899c5a224bee98d5590a57b9c1922e1aa1b68ce71c7b7c383831ecd1cb10ccee1fae0d1f4}
\pessHexLine{c6660727cd76ceb7f76f37b8913e18ef310b90eadd00c0e93d0e25d59ebf9ea7c2aca5231a8c1ad14517c4226936644fd836615b1037220c4028459cb2a0afc4dd7f02e6921be90298a0d8e2af31674ac7590da9d7cc8a75455c9862acaa57a03805e883284d99d5952333c850189933e1e111390fe6a529725549229ec252d83c38fef9c9d77aea7c8053c43b659c9f7ccd1f41b70f1e4fa7a7a42ffcf9717a}
\pessHexLine{fd971f13b81c510ce35ba9d6297c8d935d212108494fc32e99d3c1297b7c7c7284457a3ae02d6e6a3d442dcce1173a1105c3041cf8773a900f0de8c76710eff818f2b9a7078f8f9c3d9757d82493969dd3133f712fc71331251614294808d25f8facc9519c1ca9809db62a81764ffb3c0a62d46b9b42acc66d9ed5604abb5866450c0c792958a5f292bd73cbe62b652afb8c5ebfefb6b62a9734b7753e3ade73}
\pessHexLine{137d8ae4ae0451eb21876b2f51b7cbf50fff843c73b084befee15fb45f827d75e51107ff0da6ee5664b75d471f1c07d98b5cae45b7a21aada8ea7c51a96f25d69cccdc7df9af857543512623faef47f0209224320412b6584ca70b6b04e42269bbed49bfb728e1792157ab3dd2de264ee070f691fd70532010b207c8b05aaf8a2cb973d513b68e0bbd369ddc6b536c09c3d8887f0ef91d3c09ee23b4b7b06e4f}
\pessHexLine{5e7e268dcd4e3e721a6b34339c3420cd31f3b74b3b1431267788b5515e24111c8f32a2b4d8b293d96732fbf80a3df9cd96bd2328e67516212dcddf3ff1b2b0a5a729ff40be18b0c96926804bff8a55846449cb7580b0b7380760caa242cdb051f66a3acae7424ced6012d7b6c06d7a9efedc8d2c6aadc0fc79142688c65599674edbdb82568772266ab3a2c895304d906e161379871d7b34b1eeefe063da7d96}
\pessHexLine{3b06f8b43caae1ec619cc4f1c12450de080c34335ab93df6cad489013e8420c7d8ddb1fb2b898c1d63642e53025064194d2ad5753e1ddba9771b79ffebf0e17d7c043aefae5535f0e9a0d348e6a0331286851c3c4824320407ba924b27ee65993aa7cb8498c9ede91965fac3146feaa43d6b7d827f72b2ed161ef04fceb5fdfcf620762f2d77e7dc9687ba6903827251b6d028ffde910ae6e4ea042a8a3b3ed6}
\pessHexLine{12014049fe0102c46165c4605524393713572f0c48fd46fa1ac41c26b11e0a7c9c397a369f9d0fb4b177d28c8f93cc80ae83fda01bec88046d940fb7e287848752e3fd071f9c0c20cc18056b1fb3519befff1cb3f5140e34f5906d757986df5edee32d32a0e5793f68cc0769f3c06add03dca87b2856f8383f077d1b64be931b79ad2f93feaf13db7e35874958da8ef488f2fac33f186f60dfcf814795c6c772}
\pessHexLine{e03b13dc10f6903c9282bf95a6807d59341fdacf9dd89980a641ff1d8b21e1fc49639f912ba55d8adb2a6a3f35a6f35f465e982e41ba1f97d2adc5e0dab720d4e3703f468973585d5165b6f4856040014c19db1a1ed3d5726dcd871a6ee11a5e7141b110744e8d472c71c250a7f24647b2eb46bed5cd7ea23909492afc6e59a3aed40593f4207d29489d83aad7a464dc2704d4524341fce18fac85f19cb9a624}
\pessHexLine{efa378eaab66cf179cf77a9b8b6657e07f918b925163c912cc78ef08ebdf85503575099cfb339994466d5c732e38b5f7be08ef08967c47f239815cd5ce6b270922014f83e0bbeb0f1f76d59cef1a6fa9db6a7257d119ad17e1d1e792de7fead65f42d70f45f7aeea5c46abcc35b0000ff71c5359b5a3296a887457e2b9240baf79f0a35e8437d2bfc632d777bb62e915ed9ce2136fcbc5f4ea7d60999e1bd2cd}
\pessHexLine{e90e111d3e774ffe0a7e603f7922bf78df4b70fb14ee452581423d16c9df3b198859bb6e6363d4fd7d135743cdf8c3a3d9cb5cec408eb35112ee1de035f04c6d108f7f023beb21a26bc72bc3ca7a99a9b8d78f674b5f574fc83b206e9d59e75acea155c50287b062436dca2c6b7d2bf0514ea9c9a0090236fcdf3640eee7707e9b18f7b5ed82f9d0a3dae29d0c31e8a20c3c5d745aef12dab17d3f475b85a6bc}
\pessHexLine{7553f6b66ccec3940b370532738f9e902cbd0daf2fddebbb18867f3ac54c9a7e0bf43ce89c63e947d636babae8e59c6e2fc0a7747dfa867c6edfa8474a6f07a9ab023517208b7417068aa5154a53b8034ee7d1dcacb2d0d2713e9fcb3cc2c60bf042bbc43bf7a0b72706412e845342fea0e17236e2d80856f3976a93e63ed1e0dcf73826044b5196e0a5d493476fe48eca397204139a096f9fecafcbbc6743b6}
\pessHexLine{a6600f9b657265d9c3a30e11218920c74fa548da18dfdcdcf66afb5ed3217852437bfebc495782f5ec79d9335bdffa23a37526b39f62b0d06c00fe6c73ac9389b078d98f4bfd6e5caf732789812ff775ecfaf9cbe5fc86e97c52b2cfa1a2d05911fb348677935ed1144aa681a4b38b9b60ba847f439dfd354d2d721c16dc0115af911e5c2ef601a65f7274f3404f635ac3d2ba4add7d9adaa1f98ab1fdee983c}
\pessHexLine{650948201d3312259f6b9d6e44a6baaf830f911fc81d84cb3245cd559f2200704bb15419c422f7c82469cd6ee93b4665928ac628fa3591caa79c37425255c7317d9b796b54da134b3e4fa06a8285e7f3070fa96fd30833aedc17544b882e1a1047ec9b836c82320f8ff591c742def6b6e39c1fef26130987c4ef1ddfacff17504b0304140000000800000021009a0c313a450700001415000020000000416e61}
\pessHexLine{6c797369732f515241434d466172536561726368576f726b2e6c65616ec558cd6e1b3710beeb2926b7ddb52c4b8a13a44e8c2276dc8bab429505f460c80b5aa2b40baf7637e4ca7f4581360d1af4d683730c72e9a17d013f86f30e7e92ce905cee8f253b290a3480638be47c9cdf6f860ae76922327819b3e84286b2f5fde0e56e6f3789c78267fc8033310e76592a1be1b273df30b1b398cc78d6686cac3f82}
\pessHexLine{61c0213b4b60ce995c083e812913ebc782c5e3005e2fb808b98485c433784eb23907a7d389379eb45de0e76912f3380b59d498b27196086092ce8502325c0fd6059b840b5c62c7118754f09409968549dca25b1193090e2259c41318e3ff996cc1fa4623c64b64cac61cfa7b070756676dd60f893869349294c7b0c2e8eafa2bc1ceaa2b43a54c65a99f44177132473be878095d4993167d9124d3d6ab704cda}
\pessHexLine{337101754fc60895ccd38536557275b0d1484578ca32e5bc44f039c8d722f38d579c00b6e0f6ed7b17b61a80ff069c452d3a008ed3ddba7dfbc13d72828d4e7b8bceb870fbfb9f60d79d40fdb1d1c5306c6dc3f1052204ecd478338c6708ed14d2eab0d7692346a0cf63f03062fe3c99f8632633f88e65ad4978eacf17911f715ff2680a0174da882bcee0d0eae6f3d7be4893b326dcfef68756993efa31cb76}
\pessHexLine{11a7be8c70e0e06d7122e67ebc98935a6da50daad2754708cfd234ba2889e0edea7732f5f304c3b50a8a8b6251887108b360858f8d0d848210f0e3b9f2f5879fc0a18f5bd0c1fbcfd17725af9fd352d59b9778a05d2c1797028c59345661f355644ac13bf7ce55500a9f91326a8b6cc8312089d1ee4354a77939720dd436fee8abaa5ea7b0a8985c8ea86ad7e165a60a126b15a8a8e698c542367591a29b93a9}
\pessHexLine{fa1343bc60114c428109d904369b093e235fc90079a1c1b0f0a6a84e441859cc455e8c544601d63206200ac76106a9ad10484eb908389ba85acd7daee46cbcc03993904874deb721e696ca7127869b6bb8b93239afec75222cb42d38932dfc639605dbc751323e81d8ec2627b879cc22a4223e1972444258c79ec6e476b7b1eeb8399e26e92252f48262dd2367d37390a75ccab47eb1a5343312c87769b4203d}
\pessHexLine{9d3b278eba287773e53937d75ef728768dc8789125d3294a3cee7ace66fbaba79e933bc40abadecd35a5f791bedf9477c433e85170eb57d9dd1dda75c68694f466cd5e70f242cd8bd407df85e4c46db1c94470290fc24b6e11f70971879c4acb886877fab453d5dcee7d7a479bcab8fe51d72e0f6975828c28e9040633d62ed1d985d48be6ede09518e335187a2ac5884069c74167540c71f18c493adadf41f4}
\pessHexLine{1e2a65f3838a4ac1e3050ef9baaf58636dd3f59cce53efd33bf4b1bbd67df234df397abcf6ccc5486177c2b86b767c5262c789c466a86aae717f2cfeeb48ac8ac3ea282c8dc1ca08d0c6407b8db6eb8e3627f6944579fba8fa2867bba09fd3f37bf745dff090f6db61bf99ab397a8e6c20c32c3c0d334b9401e96b65b5f285f0a777cb857a25995e55a4d72c42b3543855fcd27e512a51428832a27cf3bfee1a}
\pessHexLine{85ac0ba6e2ad062adf08c4dc7e7ce163d433c11e41f01cb42a98c8679898db6d3a90cc914047c088124b30d71ae6fa4198ebfb60860a6558f5c4b0a9225e7742729cb13086db8f7f197657f5d6343575fbf16f424122f78f899aa5c9617f65da6272a1175005f409b5b780c533beacb8f3eebde9957adeb3bc0cbd81ebf5366eaed636c9382d5d82736abc3028c6931ae4c01b12826e5405c052ceb00305d241}
\pessHexLine{798aca99412b7567c8dad71a0fbd9b2b57eb6bd0f380482c5699d75cee484a75ccdc52b7c9db88ee0d369ada784af19e2eb59b2bd471681909272b8edd57395985239c4e6fdffcac72b6369d614c5cb7d585af7d25a7f08b3946971bea556cd2dc45054fc136231dfd12e12c20e6a3a6d9c2f48ca5b6b1d551a2764ab3a30949a934c5dfea484d31bdaced555e2d0f54cec006062756d3dbefcead39371f0e46}
\pessHexLine{ea53ba908142d73ec23988664a64b451a1416590f67315ecfc81d0767634612b08d3448746fbb2b69870a8a96d2e3a37883675972b7911a905c78e98cf8c3f033bdc95a826f76fae47abab9cac2edf3fc5396a0bf6b7bb47c62bd592df6fda5e81654f1e30d66bd5f361ada23d7898d126d156253985626f49fefd5bdb4c3a92828addcc6550749adcbcbb294d3e2807d41855cc909f5d677dc1953b9d4e9e6e}
\pessHexLine{fde56f9ca06f65f03997ddbef9a59aae65124394675ebfcc4765bfd567f3ba83ca86dde35c67d953c529bd33704caa21d72cf8b56a4199f128998b8fff831d441fb8866f3962351da6d5064da89dafee290e3515b20967c1bee7d4cbd4d5ddaef224c3f9bf16422c039319336ccf33611f5d1ab4c2056efe0ec3c77409d4af03e84651575e93c9e60a454b113654abe8c856784a70f737b355256eba60717aaf}
\pessHexLine{e699ed7b811fa690e56e51772e4db72fc0ac05a56a47253a0f437e51f88a56ba671fee267be9ab88ea770f4b12d84e379ff3141a3cf0f2c949acf1a56f9fbd46a9779abca2fe4f1f7d7c93d8f49a86e7763679a8e2702ed20df0c171afe2efbc6bdbab469571b0fe25c8b211b639914d299ba96c6228468d068f27f4b3f24bc17f00504b03041400000008000000210020258ca8bf040000010c00001f000000}
\pessHexLine{416e616c797369732f515241434d46617253686f7274576f726b2e6c65616e9d56cd6ee33610beeb29a6a74ab2a3c46ed25da44d816dda6017688b6dbc680f4156a025da2222912e49c5716f0d7ae903f4b8b73e599ea433a444cb49bc5bd4074b24e7e79b6f7e28d1ac94b6f04ab27a6384c97ebe7c75fee305d3dfb6e592db48f8e3d7c258a545c1eaec8db47cc9f5acc2fd5f95be89a2c383cfe0bc66c6d0}
\pessHexLine{39183a38d0bc6656280986335d54c02cd88a83b30e9a95a23519bcc39d42b568b08c0a258dd56d816e4073db6a699c86610d8785d0c6826a6da170d51a5e8290ee78c134949aad3338388c24ca9a152b38bcfd7e360ba10ca0aa1597eef0ad566a917d270a02c9f406bab05e7356d642721f3e3c0d76a5c52db39c9c2bcd1b285a9bcf9d706eb9b415c46b03a7f00312060f7ffe9d408c126f64c9ef70d76d9c}
\pessHexLine{46803fdc7da779ef0775502fabb95cdaea70729440d07af8eb1f388614a6efe3adc868921c4ed1d419cc3768ae461315ad8240b759d22619c475c56e39d44c2f396d1ab194bcfc45d56dc3f33926a18438eeede2fb7c03a5c1ecc35579fd1520ed4b96f4464cc3ea7a9f912a18707106236eb56b67ce8cc3b2c3455ef38fd081aa45c524c6907b6652e2a5c3bd3d1c020b90481ea5dd0aebd145d143a9566a8d}
\pessHexLine{098aa7a794232f84f203e304f4276633144488393db45856d653c50b51f2c4bd87187de84ad61bb8aac6e535394da38e84282af9c237cbb9e28b05a2847928913314738ed3f8388d5fa4d5683e9abc4c462ff16df2221955a32fa8ef0ee01526a26b215872c9b5ef3a8699b05a209358b4a016ae575861dbbe41c172635dd3f485ecb67327ffb8847dc5c6a4f23435493675cc0e4209e7f466da2633e277fe7f}
\pessHexLine{4b78469bbb49a6ed0bda2662062e90a2904f548309e29af57953927779c3d2c98759eb2c32370b30cc6d16dcfe4d57a297ad7ca630ade3e6b95f7c934db286ad205ea066ade1ec1b68251a028bab6c427fd3640c37d97434c540a6a12f2a121ae080b8c3667bb28fd38b74e6abe1cb4061a75d603a3bc83e9dfb40fb1ef403a893df9964a837106ce63d934d5b1393feb1a05478b541bffba2f7a8c7d5f8623c}
\pessHexLine{0bd50f2071c0322dd0831723c0e3667e1dc2f7e31ebdb997bc50669b1daaca4cbb26771591502e89608b2fc8b0e3ce12957a0d574eda079e3b2507c33bd84e8bd83bdceb0259c78ef3cce78f27501cfaf462d89e493a0bf19887fb3ff691d7ab77aa0956ee50ef7eaf1ef9f0c28ff9f4e18d9d5bf77f7f1d3d6a737eb7c27e90f6e96d25fbaa8bd7a24493a7db86c46877bf0eb279ad8a1b906142ec1f113856}
\pessHexLine{3f24c457d72ef1348d3f35319c4e42037e324963e996872747db99e10b18213e0f2b3da1099eca9ec252dc76fce586d70bc280d04f02dd74433f1e50ee3a484f5ca6e5e8c4bbee2678d0fbdc293ea7e93077ea5d04c108bfc382cb1b55e60543d6aabb60d0df8bfe32fa90bc7fd6b20b6d3f3558a4ac2e3ab2b13106c6f6e224e5f892e3379ea6db4d327b4ec0b22cc9cca6698231174c6f6e327a82204cc4ad}
\pessHexLine{2da4dc3dd522941eddf33484a5d24d2edbc65f9e7d292703e879471835f4d6242bcb1d7d22ecc8c1f89aa6ea5610bd85d1e2e6e1e9270b7550a7ffa948d38fa66a909447391fdcb96b1375c70e6466710021bc78d0f7489e5452f2a59f00be4c88829532c28a5b6137188153ccf96fee440bb94c9228e2f83db0e79bf85f504b03041400000008000000210039f2721c4b0d0000cb2b00001f000000416e616c}
\pessHexLine{797369732f515241434d4661725370616365576f726b2e6c65616ead5a5f6f23b7117fd7a7609fba6b297bb6ee1220f727802ddb4891a475cf57dc43e02c282d256dbcda9549ca3abb2d50144181be16c86391973cb45fcb9fa433437297dc5d59be343e9cade592c3f9c799df0c95afd695d4ecb8e4c59dca55f2c7b7c7936fceb9fc46689e71cddf57f27a90f74d9a54e54c0a2dde8a5925339a3778f6c96f}
\pessHexLine{d8efb9ce6f05bbd9f0526f566c0b2fd49acf04e365c6667cad3752648c48b099280ac5aa39137cb664127fc3bb3997032d735e24ecb828d8acda945ab18d124c2f05537c25d84a7045749410991ab14cf2ad323b54a5cecb0d30519509fbe4d9a084f986818bb3cbcb5ac04b1c325c576b513237fe65ae7425eff04d3d76b104b167bc0806df2187c1c8db4d43e66b201312f635ca020d5e0a2e67cbeef83b3e}
\pessHexLine{2d8421722a4a254e72fbe1b8585432d7cbd5d77ccbccea934db610764794f34256d53c39cd67a8072eefd8ef4a2d16425e6ab999a109dcc057a27e7721e46aa349738381123aadd6f899adf8872f61133d151cec30fef4107f5a13c00b4ec55a2fd973783d18942042b55a033510018c3433446f39280d47fe5cb297ece1871fffca220e9fce41b2923dfce35f3816b348c3d83bbe603c6e9644d5358c4e79c1}
\pessHexLine{cb99c8de09a559b4ce6f2bcd38d3b026a3bf6f6067110f067c3a95e2964dd8cb37cc30016f5905d6cec4bc71cab3f25614a034165986625c00f2b00878cab5389e8a22e7e59fca7c5ec9d5d90731db90674d737d027e99c1c2e167713c602c52c61039ea8845db3cd3cb9a7c090c2a2dd62a18d1f9ec5a686f08185fcbfc966b72f54a8a159e9834cb256810180cdd031dd0ba6b72caa2891511092fa550cbaa}
\pessHexLine{b03a29aa7231e16bfb1e259cde01c70ace35fbf6119a23bb707451ad370539c65597c35a992949085691d52a87d3fa92e94af382f1e1d1ebf177283008e3d41c2dcd03fc7ef8e7cfa0f18641b00170c7d8c6289d34ea496756744d58d6822d3904a0879ffeb31da9879ffe8bc3105a32215361e72aa70acbaa5b53e0dc082258a2f27b91162012fc65c86a9c68c94b453298d19004bac0a69ca3ce3bacc12bbe}
\pessHexLine{5e17770c0882a4693547d2325f2c75b3ca97d673a5c03c174bae286835fef73437856d16101917b2311f9e03f181cfb4d1afd27c812633be76494fb539d064a01aa052086d0e95b3078c4d8940c0e82951b990629e7f484eab1587033e89fb27a14cc9acca04d0242e92a3989ec909762f51a280cf90039a65add9ad1332691f8c38d406bccab38d08f561073f4a2138768f63962ffc67876173c8a4e8a8b4cb}
\pessHexLine{7196c106aaab9b4b9c17a8e67ea752bcb99e4eee3126425ab4e72a760cf0d51aa2219d090d661199736462d6ce5a43b82f85a4e3608418272b2034871497b2375fec63ffc2ac0f05b07bef942358e44be21682fd785e7881224e20e99db243208631db28d7f28e68e413f66ee9830532a2140025540050606c016e22a402c881104209796b708cdaac06db6a831e53a88a4d055b57c55d09679e172336dd6803}
\pessHexLine{4a8c7bcc08abe4e582d116f02697c859bedaac088c04c90762207852212073cb3ed7faa834d44214224b2803798193b214e83c5a7ac6ccd098b451130bac3f6474a0a2ccce8efce3d1d27ff36130e8a685a9e170775ae85303f1ea8147c3d3724fe4ef3b8d2e1ba4a37404c11bf9b759013c05c0219a7d473e4074d94ebb9e6e27c00da4ff7a77bbcac80b83c1baf7b8846237e5169e659004d824c13478448b}
\pessHexLine{291f5725e4896feb140468e68a716d68d2acd992970bbb90e610132f709295ce9f16d1bc2144543b35a5b7d54a2cb82f25c16183c4fe2f779bc47b2cf46896eccd9385986b7fe193335e9df3ac9ce4e146d028db99eabae760af44e875dfe3339c957ae0a6e301fbd251e3414b444687af8904bac2bd90555a6852086c95e4ea6bddcc9ee7880d6fda30ca63b076874701a48f933b20b2761dc6e4967ddbc0d2}
\pessHexLine{2b3b4a7a7396439bb12419342f22333b9d550a8f280417d0d0f7c92d040290d6889460721843b6b450ab8d2cc3430aeb41f2d859d7256a635fb93b7577e318934f323199c34ba9f58b6b5365f8a9a97e473840d618605f1296fd4e30bd73de7f537340b63c858784f2dea9197e559fedfdde11f9d6ba61d735c6b5e38450c18cb14f4d2a6d60016eeacc790fcb0f91e3a87157c1d2f81799d36e051c7c059c5f}
\pessHexLine{3fc6b9e1f069ac5faf2b451a250a92ca198e264bf18575562b24bca06d2c9668c4b496bb066989de6e79edb1d827f535c9197bc1cf58c468da84728e600293a44cc66c0b853f0dff8561ad8bf91b13871d52607d88457690db74b21cfd812a754ce4294e71cf98b569e00a100be216127dd062a54e1003c70c86cf65c34c8715cb08c12205e3edfcb6979dae3e222f7c1bba804f3cfdd8b1272948e2a0894b41}
\pessHexLine{d89075e38062616f77004bfdcf0ea0ec3f8a87e3f8e0057e84bfe3ef9e1f0e0dc07a71787878f01ecaf983e8e833f7e1f3e1183f0e69214effdc2c1cd6d3871e59f8dd2db489a7d4f4cc1e415310713cd4975c0a8d8854c19bebbcecc0990b7e57543c4bbe014cee6057b4a3e894d4ea0b8af17b86445f3efcf06fcc1051a8b692c641d6e8e80844a3a7679f1ec6fbe15a2150e35e7f075243b9d008ff5c3fcd}
\pessHexLine{74bc926951cdae5da8b62d0d5a36a2037482afaf1cd965272737ddcbc4a8d7ca988a0f6b709e12f92b891d392facb41ea6ccf2951aa5164ec2832815f8b139e42d2c89fd885b80a0e953c1a7441843f873926c1d7c838f0e14d81645b25a4b13860020e86d05d16c9b42f534b7d18f686d432aef8dc2ec0e36746e6f9b9db76a97fac141adae030c894b2eb504b8b5736198c77acdc8114094af42d2ebb6cb7a}
\pessHexLine{3623254eb0e88240ab5ebef11b82153c571b0dc75b3804531fb02e1cddbf43009c4d685ad6a17e0f15f8204d13f472c60bb17b37e49fa6d06ebba6cdf30f227b6b4f6370e66a834b8a02c9d61dcdf7f519a1b897aeaa2c85c0a93db31ba33b37d9bfb0b63da6a6a86b7447a171991605749adaca68e6e8d7b0b3dbb665ecf6e69810d61bb5a4a7415330fd7a3c606ee86a0558ea248bda502665048f983842a3}
\pessHexLine{0cbb446d42e9ddad77a3e1af212565b2d45606a6d662af5f7d016957aed272b3322d9889df4ef1ef7da07063bc281c4ac84b6aa5984600f661d698787e0b0ebead06c215780ad27dc9d4924bc108c14bc9ef4690d659566db07ea95b303960023e1775dfc526cec77b2e7d19a9db30018bec499154e1408d9390d7391b641e21e96091d974babb1a604fdacfd6182cb188860d593485e25f6607f66f52548bb1}
\pessHexLine{01174dc3c675d0eabe0da9695fcfc68833e714652248f008839e7d1aa3e3ff88bf7ec61398416d89b735e04902f138b655a16840f962baed202a60d76a3e0742cfc707b3658eb21fdc83225809248034d1052398427557ab2832e6757d2233d9850287c581cb3e848227ccc293e10b387394175567d2c722191c3ba332624c0bda8bed94739ad28b9cceead605887d048210b9b78217098013ba44806c0f76be}
\pessHexLine{abcf5c4c4f509ae470de727d5743801211d521d038b7f1b099e3a664e64a860a4c8a00200a2c30eae87615eaec7cf8daab8ac334ff91c52a7ff8fbdf1cbec14a6e5360cf0338b5055d14f016b3b5dfeb6af31d5e7b0d83d7071ec7c39ed23d402075438f628bc8524f23ee84e059b09edcc05869146a1dea1c2241457eebfcb2ed68bbd224ce4ae7b4dc9ecc1e808912e166819c3532eff5e98333cf9c06d260}
\pessHexLine{5dbfdd412474842ea359734fe6757e8861579ea3451bc3427d568a85b52d29abe5bc5e77c7961ef784647f4151b3bfac99b4aa99f3faf2380d828b3379580d98cec0041b058f749f9e1af177866e0ab068d0bd01ebe06c78d6ea604df7b49c146ad7ec88e1dbf7814ee5e46e6ba4582746f614d78597f23e5a7092e15dec5b9ba326545651eaeadc0ec2eeae390939f31d07c12e6495250aec8d2bc65e6f87ea}
\pessHexLine{c537d864ec2bc162db7aa3a92691c1e4f31c70892661d12537657ecba6ed46054cd2776b6166cdf3929af144c2d31ade06874599b9216ee6d908855809b3650f4e0b54e5501d193b31b7cd9af619b8066cbd192480abe0ad5148b578e40602bda9e6d2d8dbeb3b16b51358b7b3370c61d917807f6fba4d9628a9f3d0feb0b6f45428670d953a647563503f21754f847c30ef628fb965c1cb1680294decc1fd80}
\pessHexLine{f156b0e9041f17b49a2e3a2f66f623eb8b913e8ca033bae3600613e91b27bbc32285f56e4e373f297b03ff8d56240444004a753eb05dccc791d1f8e01cd1cff9f069f124f6024ad396b4347b7b6f9655ef48113ba3a0258973831e200da08ba33d53ecafba6b8600b5d40dbdacd9c9b0851138f319eab2d4cb94dcd529ddcd66bb77497ca3e321db8d1060dbe6a19ac3c7ab9a91024c855fe8b2ccb884e49710}
\pessHexLine{a3b21c899149ce87f5117982d1d81c826088f7ae6a8d986ea8f2958279e2b81bedf75438c1f293272d97aa55b104341eb92251c1c44bfaa205cdb629d37b68f266bd86ce060139fcf651cfd178333e38c6337132bc8c833bb48f75995637db5e9ecd8b90951bfc025c741c808e3e0768ad9ae2aa93de55bb156b96529be7f2637cc800090fe178360862a28948a0bce3a6b03ab14d0bb3e38e183eab3b6c8e0c}
\pessHexLine{b0c6bce8f4b4f0641bf4cd8f9f007a83acb9fbe2610d150734d8634b236f0730ca8d8a77936a47eb814b5314aa4db649c50d117097ddecec9589ec838100b009ff777d8ff57f504b0304140000000800000021009e26da85d7060000361100001f000000416e616c797369732f515241434d466172547269616c576f726b2e6c65616e9d57cd6e1b3710beeb2926b7d58f654b8983c2890fb6d300459b56b50d}
\pessHexLine{f410380b7a97d2125e911b922bc52a0a344651a03d16e9b19722cf9387f0937486e4fed9ce8f7bb02c7186c3996fbe9921c5b250dac28164f9a51166fce3f1c1d18be74c1f97b227ee921d2999686ef9293bcff94f4a5fdcad86264e325cfeb406673ac99c4a6f7beb011c73a34a9d703857a54c0d280936e390842361258cc05361ce34582d586ec6708a0a864e02cb8d0526d39ecd34e7a0394b329e822547}
\pessHexLine{c986b1ba4cacc02fc034aee4cc1891b03cd8e0a892fa9351bb94d6f4d8b2c8c51c75681768ef94f04ea542f3c48efcd95ba966eb111d0e05d356728df628368e1e6e6df7245b7253308c6cf6f5c9491dff29c5e0c357059750ad7f2730925626e036f2707732bacb1edf235698aefd3a33703b13f5d261992e7870e31986e74d7c232d5f707de2b02c11c6b0f02dbfacbeceb85e96d66346e1ceb452f3f133e1}
\pessHexLine{b067fab2d793e89f5a16a54f0d224f925e6fc5100f5af959c21e5cfff6f72f1031fcf61c219770fdfb5fb4d687c8e2da295b00ebf77aecfc5cf3151462a570791fe6421b7b98abe40218d84aac4a6b44ca4941f3251352c8455b9e9124f24670b93fceb95cd8ac12a724ce48b23dd9a9cff4de47ea02dd39673993094f4f89832d4310a5eeff3e86ccfb68a607c410b6345dadcac1f61e88be67769c8a559cf3}
\pessHexLine{d8f07c0e31c47d50c89694cf3df17e288c87ca055025a74aefd87ec49dfe781a8c705b1664e43e61600c00d106f5238f018ad0adfef8845b8bc89a7eed13aa565ecdb458f263262fccb8d0bca0128ca2ccc39d644a195e7b87eec1f0335b2b8e37bc1a2bac4b7d82158de2ac1b6f65d16ff7dcec3a0f1b8f48a8f2fba5b58936c7923974c9e842c3d25473634ec48607ad53d2a2be7144cdc6b1d10b3ebc2309}
\pessHexLine{35314c719e0689ef3758cb10bdf03e1c42e4884e36dbcef5c9c2d025e974e05842e5eb764e5f5580c0b0ea542438446f2ab3d1ccfffff0ce0352f7c9e72cb14aff6f64a6de9723c5e7f3263fad9a33e5726c2816effbc38143f0867ebb504295de6de406feeb767643246d923e9c0e5cdcc347fd4134793c4832413f071b6e19c8fe70bafb78109079f570f815cdab2d38c8f3d0ff35cf3da9d6d442690e3094}
\pessHexLine{f941542813c6166534b48d1611b1394b324cc30032b6e27ee8e50c499fba59c7df1488a6c469534a31577a995f825ae19021458ca5c48dc4243f6c70516197f3438ca7719d405fb7f72ff4ebab5f013fded2c7d527abde6f88ead6442ac3a6c9f81de00cdeb9fcf6eee5ab3d6afcf8f14f1faeff78ef4ec1736e32d36f706a0364fa643288a4fbb5bdbb43bd17ce2f4389ad0dfdacc30eabcaadb61886eb2e1f}
\pessHexLine{6b8113003705c2a10be76ec2486f140c5e70e0e5da8c9ae97356ed75361d207195463a5e92d14a67b3e32a9e50ed28a9a0578156eb4fbe48ff6dad3ffd22fd2bd42fe59c7ace4d68eb8c56d9a15e5a9a2c4e185dba2c85805ee141d77ffe4bddca41a22412f5a5837914601d65a3748448293372fe9cd1667373bbcc05767481b5ed4d98d16667b4998c36d3b35eafd062c5acab12c7f37999e7b14f4854a8a2}
\pessHexLine{0c95b807c881474881eddd7e1f5356b5379933bdc0ab00ece2a2ac497b6bf8ef7772dc40e3159b4ca344afe125ddd9c2ced8b20b3e5a0a19f3d738bbe7b62643e66d62fd79dbe841f03030299ce1c44f402df982e15e56148882df3cb69a495319c403a920bbb79e2a8261d4b9ecd4814539dd2fdb1db40a111c955940bdb13aaa0d8dda71a25f5ca667501a9484aac45bf4421fe805b41421723f0896b0274e}
\pessHexLine{b5c2791460c0acd42ef51ba45fc0ac4927d2a4496ec01cad9fdd12f03748597f772ad49aee4ef44fcce7b1168b0c250873ca13771d84c9d368ea9a0bde1090b02d43aec1d3c320e1227708d2e5bef14748fe1afbaeb098187216db32d08b030cbd3acadcbd3c16f83e50d490fde0f12d39bc31f0f5a25c660537605578d06039225e68d6e6756b37a52ef2f2eee6ee075aa0b0564b61282cab2cee63c3c9d3e9}
\pessHexLine{2b19da380d12a44ad4aa8aaaadbea7fa4831033413205a73020aef40068b1ee3607d4c51b0929456e13cde031c98dd198926d0b4b37bef41531561b87cb51a395a8d3a431b659febf0ae32ba65de62f8f9658c1cc52a7a00995b70ea78cd465df47e7f279462557c9e6a281f118f365c2bc7390f4463a0a0e9013b4fbba074cb9a64b3ee136da6f24b896963395dd2c634d533ce52a0ed4fc8a8b0628524ab1d}
\pessHexLine{215e2fcb3cc6feac929b9e543e078f0a3a1e2f2271c35b13e76acd09c68a2dee31dde927fbed964ab9204b1ecf4a2f61851b6c2e35cd4cf9f89b06afdbe12a85d787f6d5d69385ce45bed0418d384eb9345460ce421d66003370a5438ee63a8d5077c71001c56ecf2d17881f3abe7138a51eb628fafbd873fd3f504b030414000000080000002100a5b3b8608a040000520a00001f000000416e616c79736973}
\pessHexLine{2f515241434d46696e6974655072656669782e6c65616e8d56c16edb4610bdf32ba637ca929988757bb0ad168e93c04692c28d0bf460d8c48a5c8a8b90bbeaee322251f4d42270af2dda6b7a28d0f60ffa3dfa92ceec92926cc9462f22b5bbf366de9bd9198a6aaeb48513c9cad608137dfdf6e4f4cdb9b47cc6f58b86a7b5154a06c29f3a13c62a2d525646dd9197420acbbf55fa5d103cd9ff044e552d2dd8}
\pessHexLine{8243c62dd7156e1b2b52c8543d2d3998944960a9ad5959b6501b9ec194e74a7367524b81ef5590330de858e57904e7d640aaa4b10c71858192e9190726331032e3738e3fb8a1720720e4bcb611ec3f0924abb899b394c3c58bcb4bcfcac77aa1792e9a40a1296c91e8572e0ba4bbb970c659560a89d6a262ba5d9db3ba46369a7bbce75c1afe4c742f27e50cc5b245f59a2d8220e33912a9e64c0ba3e4299b43}
\pessHexLine{58c1212c7ffa6d00871338d8ab869fbb435a2db676c3bb96d5703cd88b6faae1a7cec28a8a6f9b7438abb3e361484eba7f077b21bddfc4c33808503bcc41e5d2934c3185197c2fa143fb0142866f281248587ef8c57b080d4984eb72f9f39f157a84704bcd48d798ed4114e3913ec68a629bb60140c92d2c0cfd7d8d3512a9fc251eeed61bb71e66aa62e476108d71a360ef39ee4af4d598085f66b698c437d2}
\pessHexLine{2382c12285abc68cbc55f29e95351f51fa2fb452795fb151c5cc3b9378f3eb1e36c5d010e62b66a3b95ae06e420f2d66858510c1339e8a8ca3e7a7c7617c480a0cc029d003a0da10367880c8c033a54ad4a8a08566797bdb18a7d094d9b420d2c8aff1baf4595ac9d2e1152599f62c1dc77007175e259e8fc8734c0f82a208e1a60294b4dfff85a219acc139c330c2f66eb4185f5af0f49d8b0f5a1fdebdbadb}
\pessHexLine{88b28fb3a1355357af789b2ce8c690f951b7d9eed8eccdd38249bccaa1df7666e873b8f19f6218c67bbd0ac3030cc8df138fe032ae247692ab8519b92af227132aa66b6016f68e40557cc6d6dccf28a45c6863935421f90dd203cacbfdab8669ccb18c5b4860f28557aef552ea055ca13fe7e76cede04d5f48555d5221f9476e775d62aabb60530c17d8fd989c0cc83d39c21699ab32eb7ac49adb6e661be5e6}
\pessHexLine{a9f5c5362080609b81831152724d506791d54ca2199161594664e8d1dd8a5d1413223480f1a007c34adcb8c9be06f03a6f00af21dc45738cb0160ff6e470dce5dbebb4c234dfd50c27c6032a1f78d88d5becc5df49c23731c48f09fd5e12eec9e78a73dd91626aa1b26ba1941c04e00dce367858aef5ead67faf3ac20f3a7e18138dd47df80607db5cab299b8a52d816fa664d3330a571cb3337586acb685603}
\pessHexLine{9b69cef15ab8898803682670b6d3b41429376e38f608bc9fefd4ed1febf5e8be1286da9f5516c1d8707c8c8d97a64085939ca6c0f167e3f829361157cd3b3f22fc34801e6b02739c9b381a1f191c6358defee510ffdf70a1185626cbdb1fa169478fa04f0c561b9e21137c44586f7fe0235e41c0d69c8f7c4f65eef8e4b1dd78d52be996ed0cc237689a41f44d22392c3ffefd6532da98c20c9cc0d8d6467710}
\pessHexLine{ded63252b5c59ce355d79a63d5ad945d7efc27b8d31b1fccc6482a4bf5a7f26466bda7d1f2c3af9a6775ca9f9f5b3edaf86ebac4a83a9fd74180df5d0f7d59fd07504b0304140000000800000021002c9d31a4e9010000700300001d000000416e616c797369732f515241434d46696e6974655363616e2e6c65616e75924d6fd3401086effb2b869b23a55be831520ea51415090424481caaaa1aaf27f1aaf6}
\pessHexLine{acd90fa751d51b429c2b71ee11f85bf9258ced847e500e2bedcebe9af7990f5b37ce4738b1213a6f0d56fa0d475a927f6dd946faecfc85b283e6c3f17cae4fd6b9b7c5f1259914ad63a5f6f79ec1a79260d1ebf71a4f0b7b09b9473625f8c401a2fc1614c9d72209d11a302e894901c4a9268f5d22adba2482b0b48c15d4182ec258de853cfd1a56c201c805601e888d2817f02521c75443c4bc22406328040a}
\pessHexLine{2aa7caf112a2eb8d03d604b4c3d5b0b7af5842a14149d257f4717678f46ea8766e90956b88e15199f08a38d04bbbbd1c564b218d65fd16578a1d1b573769c00864fabef4598e2a0ca16baa6ad1dbfeff8a61029baf3fae2143b9892f306cbedd74b19152052db6b40493a902a828422b57f8672c5a9a0b2892bf941aa3ab216b9227018356bf18c1e9195c991dc6fb264ca6ad3eb8564a7ae33cd5e052147421}
\pessHexLine{c976b638d24370ba4b943df09e25de0a44da91e56b81f02b38dd66183f043a1fc4e3270b386fb14a7476c7d3602c212b1f010debb9163bb11a9a923aebfb9a14704950f682a4bb859966ff69da481fc0e6fb4f91a14cab95c1c6307dbe0df5739c111677214f112d533123231bd9c5fbd96c6e7ff94535be7736b7bf95222ebaf3f476fd01504b030414000000080000002100c439d6a7270e0000673100001c}
\pessHexLine{000000416e616c797369732f515241434d476f6f64436c6173732e6c65616edd5bdd8edbc615bed7534c031420d78cd6abb445b1b60238abb609944d953817060c994b892371148aa4494af2aa0810144190dcb5458b5e05e94581d64fd01b5fb5f7fb10fb243de7cc0f87a4a45d6f1d34ad6343123973e6ccf9f9ce77868c5866695eb2f74551a6b9980671f73d919751185cbe1f145147c8dba35f3c7edc1d}
\pessHexLine{f0a4e08fe2398c2ba3e587c1a6d3397efb47ecd388b33c48c274c9725e8870c5d9340e8a82c57cb90c98f328cb78128a17ec51f71db72b87f33210090f9928f9b26030b953c2e5651aaee255c196c1250b39ce6269c2f04e112c392b83490c5f390fbbec2c0591a54893203663e0864772b41aa260611e6c12b64ac42ccd97f12513726c302d5730532dd8656f1f771258a2c88229979bfdf8934767e7bf4ad3}
\pessHexLine{f00cf7d2e9a4a00e2ba6f011b2f7c4fcd719cf03b058216f9069de13ea8b6da3c695c7c1328b4532ef74923499a6cb6ca57735c5dd743a4159e662b22a397b1aa7e00ed0b8288364cac78c34211765799a0df8548438b7d35907b92029bfb97ac94ed9a797193ffa9c3dfda5484af8caae5e8ed1536fb3011883056c06f6892a2325ec024632e763b6712f58302b794e66032dc95695d9d9c5e6a2db41074ed3}
\pessHexLine{043d48437089600a7b016b0625079b8bd98ce73c29a57d05dbc0ced355c9b2200cb5545c81ec1ef2190df844e9e364b00534dcd54b17953a852fecfaab3fb0eb2fff04178670417e8bf0ebfd8743b7c3e08f3349574958e0ddafbf601b8f0dd9f5377f65b029b8f037f909bf7f7e3474957c07e4feebcf8cf68e97e17a9f4d2e41da541b1abef317102b6c229210e764cc99ad1290d57f570e6510e5e50720f1}
\pessHexLine{a334e1cbacbc648e312609bcfeeeeff0f7be170dbb256449e1832db5ae1bb77b72fddd4bf84b92e452cb2023ed46b95872ccc1ae8a5eba5a0977196a92832634192cb0f160a5bcbb0e622fef8ae2c372e78a3d58ce75ada0f9fe0ddee9c8504ed232c028676f2d5288cdb7d08ab6eb33983564b08c142d83f651c2782ce6025545b8c0d82b5690abd25e90d3607996ce28aa2e60d90b1607131e17784d948502}
\pessHexLine{0c88341890e620806ec73cf49788528e916e363e82f482fd822157bc618e53b977d2dfed4a01e8872deec548da764fc808db6e0fddc1fa4ccac2eb3f864dc2a7cbfaca6f5997bfc820fdadd012b34ad60637064e3f39bdfef25bf7189d4f1ef9d685310567f777c76dbe614fafbffa1d1ac75fae62e6d474f65d0f6f62789da74b48d54229e143a083044036cff28c87f1efcb1163101e6419d81d1c31cf1fe5}
\pessHexLine{73b303b8035be02f4ab6511ab4e01096cf2c41934b7f1a14e0cb083755ed196efdf31f2c0ad69c7d9ca505c51d6dbccff625924e4648895366d244a5a034ff868cbff13e0aca2e40931f97cc27f93a036941aa35cec2968290e12c6aae54b25c088d3fb2055cce8d1bf0cf340a9239677a0e656535540d92090fab80fdc0f2b359b7b85c2ee9660185973d8d361e6ae3a1e1a4d1bc5db03096e63273aae100fc}
\pessHexLine{592ed600cbac16fd7e9c6e00e6ef14fb261209348f321951461224bd06a4379125fb62bb96c437067315b43a56fd659aa4701534cc530ab8c3b148c64d139080160620f2cb7cc5c7b4552919332d146b884b5f7f4d67f08b868004f2b68f7107cb9487e3b83ddc46f0babbf7fa7805c42bffefe19b15083a6486ed70f95ff0afccd37dfe05d75cb69debeeba6cfbd96d79b1a2710359733f271f150a89065651}
\pessHexLine{fe8c6765edb2edd90e71aa82c76006206dce56fab8c175f04701704994627088fcc8818837ebee4cc4c80f292604c60469227647440137743800835e8ab2464ac137adc8d55a231aeed1dc117ae73a5c052cfd75b5612411b43ae9b625d8bda59a3bad205da4c52b2efdd16a39014300c748f310d86e08ec56e4443a42e8a544028693dd0dd6d1aa89814a3817d8b550c61806cc9f433f3222097b7c4e1101fa}
\pessHexLine{8142ce5e8f2ccc3c65b301d189056efb9bbfe0971eed5fee1a2ff7cdf79eeb76a7411eb6e164066a611463ee31079a37f8441a27a99ff00c39e911e553292e8354b8065406aa6e9cfc0c49388ed438631320429a08899bb54be6ecf3ae45db113654f2e37ccc5d70e09416f761a3d75fff9ef926782aad954224869cfd80e5d8a2c979a8a75fabed1268947640451111e043dd95802398af7e13a78850805d79}
\pessHexLine{1b54d7184bdac0471b48bfb83531443280cee192f80100047d64c2e7706156f38d900004e406dae4b580c6043814eca55ebd95700bfcec041c6b3293266b9e03aae5b264c17656053672276a0099ab9dcb7015f45465a895b57b8acce1645671a3eb4995af95a3edc06ac8fe1420fd304ced7034cad0d5a472f09645db1a8d0396099dfb5a40f7e53835186be29100bd32982e7bb1bd61864e09d853499aa106}
\pessHexLine{e21768da6111946c913c1f3ba2722c7da226b31a0768459b0932b4c8aea06b39d334f5da9f67aa0b91be8ca0386b3c600b4fc901cca12f0b82b1cc72c7a65a4c1269ed8a85e1d56090b363dd6c82d02a7e9c2841ded258e33f8a2b8a8ac52d42efecd81952f03debbd66f0352a4d6dbf3796cfbbc4a5840c81536f1991b010b1cb6af6e216b3177a76af9a6d722212d4d468e0587891a807fd0e7278cb0839d5}
\pessHexLine{1df48da17eb3acddb0dbd6d0c190bc018429173060214c9b28ec9a6aa4927d1f767248ead0d45c9d6c20fc4c01f919fe18e091cc107e0d549ee43ce3a550d5d9b158056e8b7621b73450316c12ecfb4be0465ab66abdf33ac5fe59afd6589cddeb814f34b318d692b2d15058ccc02fc02e39917b3c3000fab46c200c595b079823664cf417f57398a1397db9270780a91616b7ea2b63ec9d64014947651b1e64}
\pessHexLine{35f5d80d263ae5df0ca69101685d033232fb6505bf498b37a6c7091574ed5b836f902af89f4ad1481244c42a57a18a53631a4d04a89651592df736c53cda0de956bed284aa7384391009ba4557151acde745aafe6aa369d540ad200c2d8c00fe1f01959aba5a4a257d6d8a9a8a1e658ae6525eb4bedb6a0745352bfc7e3b9eb10ae2d63a78096b7c0aa553ed4264dc16e1c69f8beae76b678d12dbdf0d6c161b}
\pessHexLine{ac8e3f55bb49343dcba10fa7e6f340b3a4336b46ed11a8d7ee99faa663daa327ec542ead1b04d9a38dad93bd6a031e1e24f0e7544944b21e6b7ba225b1adc0ec3b6c479dbed591b201c47b7b2c75cf1400ac6826fc6d9a61f504142ad67630c4b0c9cdc5c4abdc6e6fafbd27a67baa0659baddd62a5868b55dfa2c828af79ebb0b7917f115edd428c2dad276c9af0c6897ca8386d3e40c8c23d39039f677f8cc}
\pessHexLine{f92c66be6b60d351c749ea28a996b2562177f0bc1acf8fd40836c4a73f4d81bb5a0889742186d049abf8db60cb481cea012070fddb2ff69c6901bfa33b1242246c3845946e98b2043211b663eaa0ea358dffb50f2a75a092d64a3914c95dc5bdeace6d8e569f782b4146c6cdedb5c2d1704f536d445b221182d4d3173abfccd28d5f6ed2310bb093b606c62209f0f948cd2a757a480fc2ace7e85df6817ce045}
\pessHexLine{403c4de35814182a04d5f8dcfb0298d785d77cd8db81e1b87cccd12b178363e79dded0bd683e8fa7132b40cb4930113116c18b9363e7e47eef27c4b7dc0bf9107fc7aaab8287123366696e3d07a6b3aea2f6106e9e6270d07b02afc36e5ff3e8e9874e8a955d8fa4610f758fe6f4ec9d9e393ddbcf93e9208f26ec3ed845dafb04efdce5c44dcdbf7a656872e36c4f0d786cdd6f13753508e3a0a6c8d52be5cb}
\pessHexLine{276cab6be1d52bfd1010176d90d4906e0c9acf06217a6850282bd2d52b59856ad48e042c7980710192771c494a23d9e79ffb6991894e2d593671167d6ef53eb047f68cc99e06ed25f1b8defc1de46167b84fbb5860c8eaf5a7b1c8daab3fa9edb33a51821be48c7bd2056d2e5597234f9d9883835d69db55324be390d50faa0e8980c2683f416bdc35671bd5339c0617b76265639372f61477029cfc411d5c2b}
\pessHexLine{f6abeeeb1a86cf7410eb4b7f0e91e36a031a5cb496da6f3809d8d682aa897a8e3e20333deb29471fd5d35c4d97a0837502f4911fb3525763eb0ca1d2aba75a20f3a0adad1d34bb980e5247d3311d28722a6a6b2f0c68e6e1bbae31ce9ce3c648f5fe1b052af316c1d64e60f2d8d52befc9d84414f5f240335186a7c10b74e6b98f102607d25b0aeaa45a11071d8db00343b72710540424fb78c2adc0a68d2e54}
\pessHexLine{6dec00e8d7b9c931e2bf0a9d0aaa1ed8aa9208491b8ae7e641a7268f1661abf3928756659107736aa2e57b982cbd8e22d0047894d77c6e22e5b4b5769b744c5231397c678cdf707286a972d37199b2d1636d22c98d908f50244a4601019632e23af4a65a9ee2936496984776b100cf00f8409620946cb08b0362d2d944293813e107dfb200ec55900bf744ce242c81a0295c2d910401e511857cb627603f6590}
\pessHexLine{f0745574f81ae712199a706042dcbcf156e0eb761fd27b913f4516b79310f9b42a3eb93d63a33dd408af57fe85aba3ff73c224e59f572fa39d538c9f632384de6c3d28564f4ed1740abca45e5b8fac4893b64aacf46ca0375caf973412d5181d9dd7985bef687488b2357af1d7c5433a73905ac21c580b5acef3e3e17e3e97a5d92a0ef27dcffbfb77d644c99faeca7436ab389d514943dd4893b411ad761090}
\pessHexLine{2ce81c19ba420bf85a8a5ecf4e7b790d72bf0db4b1f88cc79755ab7b3c6afb469b4897da83af74d805371a350aadd5bedc8a9fe9346c3035534c671caa7d90cff71fb62af33c5481ab0e4c65105655ea0688af4cac80bed68f23ce2aab1fdd528b5643ee57a9221f1d293165848d28d043528a3845cc657cabf494923543b152b2d3ee8a9be130131c24e345134ce99ae745d39a3a000e345a7ac8b69e804a3b}
\pessHexLine{76eff0cb6dbbccd33c4eabbf14f9095fc877bf25d1023a53ac965ee300d13a71b309f3ee7710f48340bf41981117aadd3d7cf0ae750f4fc31b7bad13ea68eb45530f19725c6292204f9e8e778d91f73597de3de60e723c6df10dc768d68c743baec8fa546439bd686c83000295a312a511afea254dffeee1d0b14e6f3a3c09f1dfceff7fe0df504b030414000000080000002100abeac286bf06000000130000}
\pessHexLine{24000000416e616c797369732f515241434d48616c6654657374457865637574696f6e2e6c65616ead58cd6edb4610bef329b637d2a299da4d8142860ad8468a1c9aa68d0304a820084b7229b15971e9dda529a5ed2d28da6b81f656e452a0ed13b4e73e8a9ea433bb4b8a9468c730eaf847dc9d9d9df9e69b1f265f95426a725e50be51b98abe7a717ef9ec29e5d94ba6b4f2bc47c71f904b51159aa56409cb}
\pessHexLine{c789e03c57b9288846095229d88937442f195989b4e25412a384c8aa88c83951559230a5b28a7ba880884a979526b922892873389c175a105d0b02229caca87aad4292e5704db1306a05fc92e67652e77a49de302954e4bd842dc51251a4c614d428194d96a052147c43ea252bccf92c97b06d64329a731591e3475e41574c953461e4cb2757577dbf9fac595269f0d11325e878ba89659eb68be49253a5f284}
\pessHexLine{f24b21649a1714549367d6f70b498b64f939adedd15779918afa9296254b1bedbd455cb8a8d205eb2fbf609c1a030a5124620580d1981b777766b566788ae9b9288d6d2bba7ecaa8d431a3109c4f3efe10be3c2f6519a2bd7906e09231f93c072b2e84e064fbc3cfe4455510bf5d0a3c42be23d319997c4ab6effe9ccec2e96cfbee2fb31a8fc7b1c20d0ee66a80928c273bbdb13ac31320845bd10de5150b23}
\pessHexLine{08493a1e47b5cc35733b5a02eca8d383e808c956ad8eb92a5942fcb5ea1a19c083dfdeb25681553d01a9ed8f7fec6d2542e9c9e9d15a459c150b200b58186fc07a00b732e08198a191f1a8001fc01fb6a68946e365c643f8691c067229128367245fa21c3e6b097a8484fdc3af7fff262a5f9564dad814e6cbe864769b6cb2a4c582753c889d07a3d3c97cf01021b22653507a1a223ecec939da353b2362c516}
\pessHexLine{7417ed57c04ef26ddd82b97dfbcbf7002e3c9a9d5a21b226fabbe7095c0b38c077075704dca11efafd58cd83e8846c7ffd07844a09b4947a03e0850787773147eb56903232a73c7fc30e0c1c93e796cafeab5c1750398c612d5107362d65215398232d7e0ca711260e95aca5af027cc0ff7013341c6e096c00589f9945d95bdc0cc401aeb0ba1a964bfb37089b3bc9788cbbc6ebd148da0f418ff31d0c2c9407}
\pessHexLine{9112c35840948c4d7e1745d16485b049b1b787a4dafef4fbe3a3ba498cd1499b1a095550c044272b1c94bdb4801aeff87a029ae68e6d3d6c4b3c246248f2024f01d2b08dd7947b202ee90d23c65ee2d77d3efa2df275e3528d2aaeaa586f4a16b1b5267b1cac2dc54ef62eb93d599b34356d62da812a3417ceee2dded81a02350dc60759d95bc0d25ea487e5c0c0b15ca39b7baeb9ec393d73329b01998d93f1}
\pessHexLine{864ac52e2d67846ab8e4cc2c6ff6960f595e1599e029691cb38741b0ad32371450c0a6e4734c9996b801f1afe1d17c9a7ec1be86664dae679e57cafc06a02398ff9c6510c51223ef786daa7cf3e073c819578c3023d9aad49b8626263d815d0658c94a0e2d10d4caa6e067942b866cc598597afafda926fa46e485d185969750c0cc05e1dd52a7562ae83922f3c572cf13796f4ff8b027fca19e58e5e04f781f}
\pessHexLine{a9d300a7bb638263140e5da6e4419b4c78954239c0c1a9a4690ad35429548e55086a4446628196e1a46607393b4d99a0e699c6127d50c7b20e20b087a5bc8f4f7057ad9bf4ba852fa2152d4916982b5522a94e4c937f7ce437c08d1a2e04a313db6fccecf810bb4ce0fca1292e32f3241cbb0e309770c405a8fc0604443a03bf1a0be139b0b6c0586c92d8d88462d7700af301458208b28e8b1a5575052ccf8c}
\pessHexLine{c42e939a4e82827337563fc849db4e3af76541e4f44dc8395f0818de96ab4b686d8e095159a9e5fb71713ab2b6d360e9c16bc27698de61e73cc0eae86acfad377ba6b82f243939032a16d812c499eb56fe415fc51165d7769d4dd068a40bd375c7d9bdc4b1af381693ae0f70b4e3421332e741d88947f7330c68d0473b49c7a8aa24beadd8dbbb6f52b004af3c546bccd636c312fb22f6dcb93019f0a13b5377}
\pessHexLine{84e70c6b72ffbc3937b9db63d111bd8578b590afff3fda41997a7d016602ff7d9dc34c814c1a6fdffe168cbaa9d44603b8074d79884e75ab69defe332ae7b1593514352f061a3a14f007ab2c754ddea571e8ee1ceae2102f7c413de45b5ba2b027dbb831cec1ef1e46aeb2ad41015b09b9f98ce2a042daf9eca8f796b8cc65aa22052f7b6c2702e5e5a3ce40f738d805df04a5cff10364f900b023b727874077}
\pessHexLine{e57080f88758fb40649bb33739344d1b66cb95839a37b0d9ab778d53f675bdefd515ae39b70c9a71ae1d946d1fbd8e140427e8eec9bdbda099a8d7ee970d194c25ee9331731f0c4b413399a92a7e7883218304b6eefabb7a7ad05d0cd0bdb47064daa3f87e92b47133577866c2b5d5732763b6e62b51087309b8d78b18873dba9e9ba5280a0c6a73b76883373f100aee7d5327fcad16bbf6bebb5a29e00d6429}
\pessHexLine{fedcf91f3cff01504b030414000000080000002100f568544f71080000021900001f000000416e616c797369732f515241434d48616c6654657374526174652e6c65616e9d58cd6ee3c811beeb293a8700a4a8e148b2c619d89904f6600773b03733f2cc1ac8c0165a64cb244236a92639b27690db6291dc92c31e83bd0448f204b9e751fc24a9ea3ffecaeb5d1bb6c4eeaaafaaebafab18a779264a72c669b2}
\pessHexLine{2fe2c27fbf3c7b7df996269b0fac28bfba674155c6191fc51db237318f4b76b666494cf9bb2cd9f32c8d6962e82e691925f1dab7f457390b60ff4dc503c42bfc77d9ce5f32e0183d7ff62bf22162a4dc6544301a442c241128404ad0a0989098074915c6fc8e94118b05c9691802c92e2e392b0a0614052de362b31fc13e206c2be00302769f679cf192d01239090dca8a2624cdc22aa90a926de46a1181bec0}
\pessHexLine{4072c136f1bd4f9e3d1f719ab222a70123efbebaba6a9b64494b36ca72c6c975ccc36cf79ae6390bcd6e6b1117ceabf08eb597972ca16883366d148bb050c0c32e206ff76b1187f5f32117f08c07599a57255d27703e260d3e1a856c43603d054e879313f2f0dd0f2e3979458ea663877b33d793ffc754a46fc05299209c702f656926f666c15bc765637336428b6782a52407f180799e551c7da3e500fa7a3f}
\pessHexLine{2224010b7c834f9fa98851abd51a096127a29f19b96e703a9b0aa0c9abdf817fc3324239524bc9b0ca36bf268ba3f137de02fe66f3a941783f88008150ebae70808134b0e663670e48c7aea7bf1db9de8bf9f8da73662fa66a65e17a47535c5dcc5fbe1c5fdf1e79b3e9627c6d247f18945cc6297b5cf014e0e108eead160cf63f5e8cdf8360bbe1bdd05f2dc5cc3562cf06c5b67cd731db076ff61251accd5e}
\pessHexLine{0f42042c490c46070134958acc5da98b27953a562a7a73ad2b0485c6bf6ce0b7c2a805fada935a19a6f341a55a61d7d30afc07663bb6ee428fcd7f732c9d05b8ec1e581b0c47465365db33efd23bc750ce45fc19729b98902e020a812a70e94b44c02c64abb2e6cfc459d384f200743c01f9d1c35fff09db00461c5b4d60e31616616b3ede82cad2ff8ec424d1c9c377ff7061cb598c8f6ee753f93876b6f2f3}
\pessHexLine{d6716633f9edf962eada1492d66100bb00f567b371f47c3e4508f8ea68e192946429bba39601ac4d9c8591f0f0fddf0def09a6bfd1034110453ed750d2722ba897ab80c2919841cd1174aeb555c20164614e6075265d0434cf4eb1fed066dda23cb1239ff26cb72aaa20b8395527b1110f25bd25b7798ea6f4befdc0e681d466455ed5fc3d63b8567907ef255fa02a9c96af5173df77fd629fa61a0704b63469}
\pessHexLine{59cfc8ad51308ef033dbaccca5046b10467bc23391ae7895baf229893954c832726b7d3b863e141ff883f67bf8fe6f7ded3506d1189316515a256d4dc0f4795544d265a744c0c5bbe29be6c1adad0794e91d5a62e7591197f1e7b8dcbb103d2d690de055ef34120d14ac910c1f86c2d4c4efc2ed4ab9d1207741c6ef847ec04000ed87c2449dcb38d446c22f7061fb60fa073db96a0302045998e00ef1f26c55}
\pessHexLine{07a9111687f160c40f6768b8a7611cac348ead7de1de2f05e5050413da128e821f7012e81438bb83854da9f2ab634557f1add856ee6028b86ebf526e646d2eb04cae65a13465b288bfc592a50b24d8c7f45e27646dd65465ac6fae486ed5cf88877f0f7ff957e31e5054f57393aa75d9a0ecd682d44f8759c5375912368437eeed66f3a05a915a5a0bb0be3101312ca00126194f101e62af2845a5b7fef7df3a}
\pessHexLine{1a7b3b5a1329e8b4a6ab797a46c7164fb5b70edaf32206ffcbc8f8d2beaa1286cd5ee1c3e75d39e489ad8f6e6abb03ed400ab2f520d76d95d64d1d3c8f55841950b4ba64435314c0f753c40d53da65ab46cdd9befc1e7efcf7d9e47c72f9f0e37f70c3041d9e4f1fc6505ec1a96680d4110c4c5fd3d207a3610a604159c12f067608b349c8ec555332911aea46c288f82e2a4d961a5430659b4c2a7466b16058}
\pessHexLine{19809219e76027a2ab3ab9320c105b4f977d5907b1369b72c1d068e2a35387628f9b5b47c62df984c79f80de139032413dbe652293c5ae9b481dd7ba6dea5e763e4ede4bf91ef9d58d2d69100c29bdb715b87302d0b38ddd30b5a73fc73d795e4f6124eb287163eafa90dc41a339870576edf9440d26a6cd8354c0f1f919f903e40b0cce24822a008866b6c5895a0ed184f2504fcfe0fe30c68910466120ce27}
\pessHexLine{d01ac30164702055124310aa2852c9003832bfa820d80cfb506a60795b81ae802b989cfdd4e829876753a06c8fec2444b42a94b335e3e7a7afd91fc14e647b83856a836d7352572a618eac9a6795032744d4148658f5de299577cff6b7f35bc7ee58108dd2ead007c84cc7ee4478250f8fe2be80c9044fb575fdb7cae4a672e2a8ab4b570fdb1254b2cbfc69ecaaa077ea2207c52b7f97893fd9d1e1e5587507}
\pessHexLine{75b9542dd9813ed8946809245849638e6f22824c8445671cf90598950f510b61710e31315cc2635e829f71a5b2952e0b3bd78f297cb802b9e3a7395c10e855c37221fb797bf325aaf8428da461a86b2474ea886c38966d0ed1e29021d761d84a198de1cf894e5e2575b537b9e7da3747967339c0299ec2b92b90f3403ca0d75540c84850c350fe08837a73557360c47d9411f7f3fc6bfd0497da97b49e7deb56}
\pessHexLine{357dfa206bf203e2cfe9f506696b1afdd818031a8388bee73e9eea2be0915e76fd9446d61c2f900ec7436e2f4ef5d2d22e2df1c68c28873cd4d38fec8d60478d7b8ee990ea23c09aa4118fd0b8f85272673b9612eb9663a1ebb6ab6f1819bf6811932017fe4c1f0f8e6201450d287e26e0b20188c7b72d2d946b430ad97323dfab2620ca5a126f8d8b034ace87d4941ccb035acc3b7aa8c80f20b582e8421eaf}
\pessHexLine{67d683677286d25e83a301fbaae93eacc8fd791d02bdd22943023a118846fca7ee4decafd537018eb6a6477b01aa1120df48c9633c91ff60920c3908e06e4ca6984e497f6a3729dbbbd6a200856fc0b9ecb47fbf9af46c08ba1b3349dd27609b99992c3536fa792e7d3777b13bb196eb5c5f2b1bff8f459724d0d9be2b8c28e5422452e1d7cdeeba50a83c1f311ee2dfa197f9ff07504b030414000000080000}
\pessHexLine{002100880da94b30060000131100001c000000416e616c797369732f515241434d48616c6654657374732e6c65616ed557cd6edc3610beeb29a6a76aebb55c3b3e05708bc46de000f971e2140162b8022551bb4c285226a9ddd5ad2872681fa0c7223d14680bf4de7b1ec54fd21952d2fe7893264d7a280cdb12359c197ef3cd0f45556be3e04458a78dc8994c9e0a55e8f931ab6b5e9c30593ee1d645e29ad8}
\pessHexLine{636e45d1f03bac12b2fd8a2bcba3686ff7137832e5e0e61a9456423de7b91333be3b453de0509185521b92d18657b09fdc88d9288187464c846212bc5cc5ec0b1b31c38157192f0a5e40d6422916424d80cfb86921d7da14b8c371100a1c9ad4f8c784fd4e43c9a4e509d989989ca0c76e5a8133825bc85032b83206ab413850a4132e1beebff74e0bd726b0bb172956715bb39cc3e9d76767c9a3c7b78eeff7}
\pessHexLine{b0d828d23557e08f7f5b740fb77a8bf7d81c1e354cb9a6fa46093c7875a625d93a353a63999088a6c88fb57246cba0e9be2e1ac9cc6dc3543ea5fdabd1381533ed220436d755dd3896490e969cd52aec3e96cc5a8a4e14cd98115e209660e026dc435b70f5f2a711c497f8ea9fce1ff067dc68b8bc88a28297f05c0bf514818598a1887f92289ff52f66d43fc5726787de8e2280ab57bfb364c67025a37f630a}
\pessHexLine{9645bec0394b6a837e19d78eb3e1f1e2ead51f51541b31a3e891595ed5ae0d6aed9aa79d315c3c222bf42131bc967842dc6a13c9d50483e9833d98bda65ef2d29d3261205eb4a45238c5ada5932d5f56cf130f3010728b36d98778e9a2198d6153e0605d60b46e1fb93ddde6807937075654a3cbe4ce8603d7040ed0015d21b197f145560f3eb92ef9ca46ca14032610f705b4eba1c5b017c44e953bfcb080ab}
\pessHexLine{1f7f817684cea17b9c08f482b7bdd397f8fd687da1a5b39d32ca5d9f1289ee321c13a021be2e4563832c8f17e37644c7c728a211c34ba138c57cb1a450bb7c2c1b055338fa02061fe3b326736dcd13be70301d8dbf4c8907e019c1402bd9c2397a38deccaf04ad8f9fe12a5137c58272ccacbb80c652adc9b59a985b6602bd00f0cb778296e2937a4016ab89d4ae2692c7720db40de211880156e921def1cf86}
\pessHexLine{d01d80f279b63c5daf60bc569c13cb2556095ea45445540169f7b302ee03e6921c8f9e62cc2ea26b07a21c1ab8b29145f1941842694224f1e970f5c36f4bc7e9cbd1eaeb417ffaf721c890c521e756c8d2a852cb6248735cc16322224b7ee3d2ebbf304e586661aabce920324df657de5628e457a76cc6e184ec0c44e845880b9da6c0b0f31efa9e3b27c1a899874f691f1eff304d0eb680ec0bc55694cd5b51}
\pessHexLine{36eb289b0f407959abde04f320f1ffc1796f7717ce9cae81950e9b2f4d0ba530d86472a4be2805ce177e6ec8b5c48e8ca82470b7c4a940f8918246052c48ae31ca465a61a32105d863257df423032dd4d898706429764b96e3880496553549e8309ee02bca10b0ba246b336efd74410d22cc45d8f828020feb1097f5c630ea5a03aa525e6c98318e7114d056d0a6a46eec94765e9fdf127f0accbf51a21b87b3}
\pessHexLine{c37a428dbacafeafb49a55ad6b04a24ed893dbea466dd27a6835192b70f9f59fef41d5c0cde0760050064fe69c5cc0514223e20b5f433f1f481c08d8a198daa6f6532dd5c2987a0acba8a9bc87172c432f7c296d010f11b8c81748017823966b66bde9add806c0286421565d6108a7fcf8868c37b45a823a4b43045707fa65c8e23b8df213687277f9b12bf6235fa2de2440da9731dcbf79f5f2e7d1de2196b7}
\pessHexLine{5fc13679ee09b21ad9cd4ae4bfe16bd6a6d8b9687297e8d1dbdc09a8050e489e3a1c022cc1b215c1ce8794c892e294ad43e30c9942e5e66db8fbad175e3404692bf26b8852d9f624c4dc411212be38ff0839160647990ff03dd4baffd275eaeb4286427b4737065b40c169d2e0ca75d50da70c5ca512b172759bd066aa8e15538dcd8da8dda7362a99900d5efe32cf4bba2e368a5f36d809b0c41a6e51292387}
\pessHexLine{e9aa86530ede12c570f7f33575e8a7e803a3b1a7d7f8d1498b6dc1b4be1eaf11353efc2c96dded64c7740fb8adaf4d081ef73c8ff7f70e3cefbfdd223ff07dd91f375027ca84aa4341ed423766ced18d004359a554042f8039df26bd9e1e0bd466a77abebd780e0edec084c47b95c478115f3a4bfed83daae35acfd3aa91449940185a408a867fa5bbfafe3b88e905b52a3e81789bc9fe23591ec161d78fe26d}
\pessHexLine{aafe797b7fc6c35112f224c63328bc7ea7aaa9a860471192937eb7dee9ff06504b030414000000080000002100cb8d483fe9030000a108000022000000416e616c797369732f515241434d496e746567657244697370617463682e6c65616e9d55cd6ee44410befb298a5b7bc6eb60c320943091a24dd046bbac860d120794583d76796c8ddd3ddbddce6460f786105c1188e35e22014fc01dde649e84eaf64f}
\pessHexLine{265112561c4635ae2ad7cf575f95cb7a25958123c1ab8d2e75f8e5aba3a75fbc44aebcb2b53c2bb591aa4c79159e0a830b54a762d598afa55af62ec3cb9f97a2347834c7aae46226ab8d9075c92bcfdb7bf2017c5520946d041094602fe70a324c4b5d4a010a79a68183a6809801578a6f40e640a91725c5278754aa4c075e2a6bca8f1a4aa3e9fdcb921b0a10001719e452d51a0c655a35f3aa4c21dbf08c84}
\pessHexLine{2914ea425619cc3790496b138b109eec7982d7a8573c45989d9c9db5ed777d1e97643069e1c9150ae894335475635cca5e756654939a46213cadb8d616aa5ec5ab23559aa24643453c804e1fe619214065e110ce1352b4cdf27985a031b5593d2fc31c56724d30eec3f6fb5f61fbc3cf24afe19fdfeca307f0063e84e921b028887cf7b81c475651a10103fbd3eeede501b07864c22830613c8e7dcf23e0a4c2}
\pessHexLine{bab5277a8529b0659bc527c1baf7fc309ac6174bd8fef8fb8e2e9ec6239b88e2cf3794b61459e32a8625ac090457c9b7a8a42d05af786a60fbee0f955701fdb6effe7476dda429f917e443cf009a280652541bf8c6250a0a2ab708e3809e12eb7c7e00a914da6126157c7670088a66dba2442c31f09d683b780b8cd33f9a02880e33dbd594f238601cc854fc5d96872b852b4ed3e59d6766bd06e2017b687ea1}
\pessHexLine{594b10fee07013d192bd4de8f7d907820ee3611f8f446fd6af1b5b81cd1b5ef2aac15127c9ceec0e6508ac751a75a273d8fe743dc40e233f7059c3355531cec2546a33be31c7e389df02272f5115b6482686f14f613262621cf92331a6d2c662c43e221145fef853929fdcd0c711e73f6077d365cc4d885b42116a48f65f20a383c3052d648fdb73dc846b2c1705ed3bebef834fc85e4ca83b16ef13f9fd0b07}
\pessHexLine{97df72b28f1a937d68450cccbc6f880fceaa4df8ca46e0761c05bf4438a18e3a80a7ef5fef500040b643ec8c38acd624fb6a12173878a494045f07733a8b6a93f4e9cffbdace1e23716227ef98ec7c8f6fa190583efc1f3edf8bd10b1bfb2537612517715261a2b1ca41f4e6e7bdb96e2a6bb54259d06850ec8ebec2dcc0a455f32cb36a2b5af71710f943d2d9b03fddf9ea9668e746d0d3df7f415a70b140e8}
\pessHexLine{77e7ce5a8dee2afc9d7d623bfb49ccf56fa89bb8d9b6b3b471694c8935da71cde870d19aade1bd534d3b7931b15f2d7bd5ce5dfcf6769ee67928738a0c8c9a5ba823b500963702aedcde5d4f0fafeedb8f13ff56ffece16be7dfba12b79ba64b41a1db767b249d9fd5023770ec4c8dc8ed49eb57b0a5f92c8c89f0b2c605f73c1499fd3df2f1fd17504b030414000000080000002100f97f484b36040000fd08}
\pessHexLine{000023000000416e616c797369732f515241434d496e7465676572457865637574696f6e2e6c65616ead565b6fdc44147ef7af387db361e3340b79096c509a1609716968784389356b1faf47b2679c99f1eeba08a9aaaaaa7d4348f086ca432540e207f0cc4fd95fc23933763749132e125aad3c9773be73fbceb165d36ae3e04889bab7d2a65f3e3a3afefc0b14e6c11af3ce49ad227993c8c7c21c774e97e5}
\pessHexLine{add727156d7351df22209574789a8b5bf03f510e1768ee4bdb0a975751b4bb7307beaa10dc4a8397001944606e84ca2bb42054018e440a74681a32609dcca1f496a03558ca75a45b3482b65a79516de442926158a15c54cea6704fbb8a1072692976c23408b96edace6101a5d18d57938a0e52d8d98d9468905ccc114e1e9c9e5ef17d9b4132aae03e2a8bf7e4b038aa1764db55cd67620583c2a9335dee3ab2}
\pessHexLine{381c7c8afdb83ca1883a273c5ca4b40a3e89798d6031df5a39ae850d698f96c2482ff08d8203d83cfbe15b8805ad28f5a060f3fc7b3e4b206e292a69916e9c76940a01efc21e7c08d3739544518125988e11d8d3f861cbb6201eabfca853e991b22baa834a1238984500b2845a980523eeef4defc2e6e56bf0e95674e9af15118c6ee39b4a9d3ab40e4492eecd281fb8d503789b9c29bb26600c219ef7a01b5c}
\pessHexLine{080aeb6670db62eec1d3a6f56e241e1b6bd2becedc001e0db7f135dea6e89d4046d39da36a44516be492d9453e6b830d94c264bacc947619dbf2a6e28a22fff37728889e445c021eb807b1a53e209a91f72a39dff7798ba7079b67af93f3f8fd777c7e03443ce58358edee27c90157d10b79857f80a50ac1bc2794b6b355960beb683defb35c2b67c41da86a3ea8c4923a465bf2f4ee7f4205e854a9ebe28d42}
\pessHexLine{c8ee5ae48e7967d1a5b66b28214ae1024aca6f46bfd92188b91d4f33d2116d5bf750bd59c5ad5e653566e151bacdd327de3f72372586ef272979af2cc99b157cbd79fe1db064d3d567d168fe1282e1101882f9c2bd5e6072893b3c6c76e0a1025ca2e947721550534c13aaa9acb9472b61f96a2ee6b296ae07e1a0d1c45cadb8fed21493880752c030d88674b5421aafba40d54985141b5e74d475e334a3f4d8}
\pessHexLine{713a6dc7cc48a85c1b43ed3ef280c9f153b2fb9eaf91edf21c2d55e64a4f102b5efc42ff27b0ee27c4bb78dda77b9b973fd363eaaf96a2a62e13c0e7b34b9b69c23362e8bc6b9869600193a041124e60464419493050805468635bca0e3d15aedd301666871e75bc19eefc4c2026846addd0ea63ecff43bb7b83a5b73704c8b4b9a9ff33bc381b4482639b57bf5e7d01a6dce463eeb7be8550e36b1380046266}
\pessHexLine{7d353b64f3ffc26b624b922493cb137018bbec9dd51d714c6c5efd36a6788848cf9da0394fde3e9e942c345138c10b12e4320d06c33063ac30c0b2b7521c5dcdcd76f80585001d12c4ef57a23e59a4aab04a4b5d3226e6ec0350da50e377cde4a32cb80bcc79a3a187b928fcde8f1d1e8f8f89a03d3bcab962c2b008c484fee31ff4a150a44193cce145a8a8a5af8860925e5393ea2c8a5015fcffbbf7f25f50}
\pessHexLine{4b030414000000080000002100ba523601d7100000f53b000026000000416e616c797369732f515241434d496e74656765724f726967696e616c576f726b2e6c65616ed55b5f8fdcb6117fdf4fc13e14916e65d9bbb693f6d26b603bb613e49c5c73060ac4380bd22e77a55a4bc99474b79ba040d00681fb961668df82bc04680ae4bd7dce47b94fd2992129515aed9fbb38415bb73d894b0ee7ef8fc321952c}
\pessHexLine{f24c96ec9e08d3559114feef3ebef7e0c9fba2e4732e1f2ef9a42a934c0c92be5e1ff2507e24937902adbfcfe48bfe5e8f9a4e83c1cd1bbf60e6ed4622f2aa64899a8b5167364d8a3c2c27b1cfeea5292b63c9398b642826312f98e465980868e58334bc60d90c1f13c9163c2c2ac9a72c4e8a329309740dc5149a4ba00b5d340556f0944f4ae8971111460cf8ecc6cd8108171c269e7076f2f0f4b4a5849684}
\pessHexLine{832ce782bdcb45c1ef27fae15e3a8739cb78710c3cb55b9e8639679ace6929ab49096c9a860ff8ca3c9e70b9a8ca90544d331003b5faef57d3392fd9a3442425bf17f13409c54996ae44b64840ab34a298c09f29bb9fcc3fcab90c410d85fae1411a16453241ed8b4c4cb205c81c4629076d4c68c282974196e3235b84cbf7c0a865c4c3b260e3376fe17f3a1d3ee69377795ec6ecf6ddf66f2fabac3c911c2c}
\pessHexLine{3579c166615af0c1208c22c9cfc1238a0b30c5e111332ef171257cd56afa3c216b595da8c1a7ff377d1e2ef34c70513247b04376f9c5df5d1ce08c0f2fbff8da7dee8c46078ea0e79b776fb9834151abfc411cca39a8a719771173c9078ccdd2ec02dada76ab35efd74fccf94889e9686184ebc270e5638744c67f8fdc6fc52ebffc9b12673098f29999dccf2507834cd9679a893f3267423f199e1c7c32ac0a}
\pessHexLine{d77e013961b6cb6fbee33e4ee5cd2ac16276f45be6409ba2e2ddf26e5d7ef32f184573bbfe2c4b513887fb8acbd8859f6b9b18aeb2aac430b498ea7271c4d4a4ba6b5ba8470978cae6c1ce05840dfdf835bc44d8b9361c0af4ea7310e3d04ca015e8b114dcfd899a59f30e9d19739ef8488f4c7cf9976f89f6e5ab7fb2273e5286169a005ba0e784a7696177558c5fc830ef32fcde2a92c9744fabef671794a0}
\pessHexLine{5212544508368edfc66e1509e0557e08c1770e205216f0a2808d4f21b632392dc04c64a9f3502614aa16bb213c0110c0cce865ca6de21c1acbac0c53160e47bf193f176e6d660469640380b50410e460119ecc635093530058830ca10b523dbf0b4aa240fa1602e9ce814561914dabb482fe317231c28e6858418415fd50c561bd2af8791a0a1632600c06614fd77fc157fe4b43f3345ce4a90a777481ada43d}
\pessHexLine{941284ddc3489f3cc920c60dc3adf9215a6b753a531962d01b2eb023c89bcbe43c2c39432f991144ad5b1acdca91ed9d80e103062fb44eac35d0974016f4f5ecccf8cd22cc11b94f6436f50b31f5d646a80808c9250c8fb07c65922f90cf4047b03323ad39ce180de8889b775df7101d848c0aaadde102604315645af6d0d5017f64383a8957b4922819500bd10a86f0253833eb13345880f2f0057a03d50dec}
\pessHexLine{cf0291950119dd4130f8e1fbc6ab1447d715a96631af8a3898844509cfd12a9864a294e12f589c62431c9e739667884cb7ae4093b14a00c44eebd0a236a50c88505819fda25a806c42f039436008e01f40431815a635803160fe744500a79e9c3cbb08521ea83fb3f2f24f9f1377c0ac0fce7bd7f5817751407f79c19e5d7ef915765c54e9596d0a8b804409908213adc0b127c994bbf49c2df83c743123bbc1}
\pessHexLine{9a5c82153a24d4920231048ba7e42fab4452da04ece9dca9003f80dff111a6ac20bd4003ded099162918961fa414626ac0e58a122d8c2d1d76982e39256bd6048871b532602ce4cd02b11d1d48eb1896799d3cf44350ddf12576cc3520e9c6f789e2275c66ea67884cd503349f2052fb82bf811168882cb0d709e477f209c20d4e28f92c591e733187e4481146ee1f5fbe7ad59b2efbf38a1705e89026527230}
\pessHexLine{8d4d9a65f6b81d836b248cb988047b8c4b9fa643eb7297184412704e6be281f352674d9036a99ce9ce2dd7acd10bed19f7c067007c16907916653261334a4119205c369b51920d4aa634fa461416bc890556f2a2d409f7c04ac12f002d412236e702b3d444cc81c24aa7f210505561a7f1b5cbc83e2c4e662cd5e9d3ddd11843975c53d43652a9a8f10a9d6bbf6b7618c461a800064869b7a231fee8085247de}
\pessHexLine{5053f462a11753a7976091f309a2e6c85fe48dc731957138fd0654480a4edac4a49e46d9aedb4c4927c43964d7acc16993593aa3a1e27f8cdda89363cdae3610a710913ea7650a62d76d468f060383cb88dd26315c0f5148438ce31ddad14c8210db6a4c8ddfb594f863dba5bb5bcd4623066711af438c93aeb1e1b71ffeddfcac0de86c31b6ab0d4b5cc1d80276ac0ad59ec1b4de4686bc29e82de02f098f15}
\pessHexLine{1fed269cfb4c9bdb5a0efbcc6df4dab5bab3a753b9b46868b0c055e5319bd346c098e45a348108bcbbaf5331b4f4f468c64a59424a365a1940a884a21c5ac5c16e19706b4381711dce159bc4bae253ced24e2e4861f3509cf31476d4cc39aeb730f8476191e34082723c7ccb3d183f3f1ede718723f5341a52bb7e831c069f9f8f87e3f614089ef504866c7762f4fbf5140a8706b413faecb8de25148b304de1}
\pessHexLine{4d409c1c23a38ed6818280067a5c7f0c5d3a131dd7b187a87751e0eb3160b29fcd1e09824c6c5f527b0fe169b6c0328d00e398ec2ae588dfcb0212185c1e8f608ba2e650f67ab62cbc4d7482f330adb8877519480bb299af3b42de5cbc280245f0ac4ee3601a200e3281be718a0fc3d2efe643ad6488546586f310d628670944505e763fcb52dc5f61c312d6f1650d69ac4ff0083d13f505aa592acdb6bcc24a}
\pessHexLine{1d69b6a5568bd10ae9c4e991942f02256d02ab2ee4912e06aeb35d63b843fcc77f58bc749b098b92c3b8555bbc5ee7504b278ac2564a1214e44d4b0243129bf4f8f778384d611f7b221348fc5798fe7ec057ca3991943daedc7f9c990f7252010b80b375144d041c0f777743c186e303a3fee11d9032b079bcc010ba285ae6a138500d018683ee8fa9f8457ac642487a58a91b09851bed4796c8a7316c2948d3}
\pessHexLine{b3441625ec48c01e5bede0a257050a1d576a2341e65c29fb2203c09657c4d905235b0d4747e47cccac07c45dd4f0139bf880cd03c687fa0338ae9d96e5831eb57738dfcd3469b956ad5a031c9c369c4e715afca3c2326263bdb9b1b728c6d170237175055a31a93588316e8852546d8531e585a2d97431c57ca3b38657f0963b076238d2d132020dba83da34ca39408a81ed0fbd8a707aadb2bec4007d56636c}
\pessHexLine{f1b282dd5ab1c9a87714d5cee6b2c5bc629d18a704f2ea96ef681b4d3fd80096cd2a31c67551e875513b8a7293cdca695ad7df51c7da8d225799d835da01c9d6975073e810445925a6b0c1380468544fbdb94776ce650cb0d2a980d06800855fb2bb078e2936299a9800745aee741b4851edb603e776b7d768e40e7fd56d7c735d26cc9d36c9b39696ae09440e35e3bc6fe41350e871322b7dfafd88d86e441f}
\pessHexLine{1f385dd96fafc9bea69ce1f8d69aa0777a140bd447bfeef61cbfe50e7b14058d3d4d6b6abfed0e4190bada095951992cc0e965bb28619f380063a3e176cf10daef6f1f4878dea175e10ed7aa67b4a9ae33324dcef43a05849d56a9465bac735b3ded5cb2164b1d6e39d166a1008e44cdc6297627ea087f34b89961ddd9b4d26a7ffb4c76b68bb1b43c49bad68b63142edd8ef7757d6fb376ac43a3760fc390a1}
\pessHexLine{39e9a1b9459716dda644a6fa74295399619209ac7e94ad74bec78b47c32ee2a0ffc67268072db8e570327cb1ae6cb246a3eaa8abeac812326aa95a3941a45d18b1123af74858dbbc96728d8945f8874c269f72f6d9ac3bbf35e38cf648affecce65edd36a7f319ac8c0148796c41651b3ccb98d1f39c89da0fb288ce7b2fbff9ee8137f572f0633adf3aa2622956db04c71f312312980f3dd0cbc8d4d34354d1}
\pessHexLine{954e6302d8d6c1686a8289a18536cd399d7098ace39d4095f89ad5a7bb8a061b56d1de950ae680a53470d7d5a76a854abdbb0e5628f237571afb8f3b48abf62e6e8feaa84ecd7aa6528cea4a655d12d5af33acf4c03e5ca930c7e4785d60d86305e0f17151d793248bae555352b84a80d2e34424e16932177c7a42ac9bad2e614c493df1144f5389ae42e565458cab02291e36d269406f854b555f1b6c63ea58}
\pessHexLine{faa03ec04643eb70b4cf14084ba0076eca46e6ecb21984fd3ee610a1f08eae26f34c950845261781a816aab6af0d9494ab3a7be6cdf9469b5cabbbe93d974877d9d4399ca561463f1db4a9e810c96681e1acde675bcca064660a8380bbcba9e31abdd5a1029d718d86dbeb7c63734ca4987676aed74dff83ae82c8c2ea6c0624536e0e38404a0adc6657134024d22153376f2588a8051e5da1a649c870958a26}
\pessHexLine{ee35faeb72a60837ad2b64d6d6b5d53d16a66f820ad767ef0a46ae50018fedd279d53e20de5903ef2f81ab0ab83950b7c8ef388d69636497a0bde507306b01658bd106c4aec06e5dacd5b8b7ab66ab8e6ab01c3b6e719687ab9ab3cecd201f995a0b361425b62950b5e9a8bdf6f409d22ad3007c151471b70f7662ebce3cb737c8c0ed6b1d319a689f947957bc36316b2de15468c683578d4f01e162dd7f7b14}
\pessHexLine{6fd99adfa60549a51578901e742a56bbe16a58999b2d0d6a05d6711ec3ab57ec16b32f8e982e40dffcd8b948d22667c53b0af129975900033dfbe5ac55dbc3fad2216e629c9db6a759766f747e16bb23c285fa100085436ba209bdfa052cd7bc6433783c635581a791e4f0adb85337988e3000eb2c0735d3ea449b02d36b0cffd6fa35f9ea3b81a77a196a0e2622c67b4c1bb2d7f2bc00161bd73329aa85f7b6}
\pessHexLine{88671de777acc288593f4922bba065bce2f2cbafb03b2a071efbc9aa24714b4c21987402c9a1a2e49e5b66ed0e7b6e9c319d6b922c3693d902531a7d3343fff4b64637d70e77509e5291b25d471dd717733fc6afcbf78f5fe215fb9bd678b508aa357ed3d11c9dcd4166b2dfc95cec6e5cc6d62e39d98b92ca8c9095b883a6975ffe750f407536dda362b14b58bb0167b78e8bdab0bbad6bebfa61b007085801}
\pessHexLine{afb79ac1eb0977c4adfff170df55fe7a1d616e03f36b906f9f5adcf5d8ee89f1b5436a3b6ad5610e38561358cd450f4a0d43ddd3ce47b65c093109b6bb3d27d98f446fbeb2d7c8f564c68a25d410caec8f3cfa336e1ee09f3ec9afa3cd6cd6ea3a4f93f4a49c05569881f27f8ccf6f3f67ef7186da13f5f683ee57ed3aaf6f5f1738b2ee0000461f1f1ee16ed26d9fa1d9eeeef4ed4ff5d423fb046e83a3b6d7}
\pessHexLine{a3de6c0b556b522a54a1beefe8d41d4c83a51243976e9e3d8d79f35d47fb1b1154441caabb878b5054c544267909b2a974d0835d50fd6d84f23ea64a371edd58cb9aef4fa67cc98a6a32e185fa62e43c4c1308b995c7e6304a5d749c705926b3844f07b9befe5a5f920c4b7561806e3ee2865ddd8aa45b6ba6f06566db708f0abca92997966eb77cdb14bc7e860b5726b2f5f714376f83a719edf4536c866011}
\pessHexLine{6d097afbe1fbd6271ea45018b7541f45f453f1d53d5bbc660b8eb05cb947e0bc8632568f9fb2fbfa528cbef3de54939f12a098b7fb163a994f0bba736ef8d0a0dbcdfeeca0e7d303e7e97a49affd29c27dddd0fd12a17764abfe87df364143f7ae18d959bb415da8cbb269f782636359804dc9276a78ab9cae830e4bfe1eb28b0fbab4debfd16b22aa60983d466d729e945e2c3585fa68c09aa5d53df2a2c88b}
\pessHexLine{a36e77c348abb60fba0070c6ffd640e1e9baa9d73d7592faa7ba01a6e9946c6c1d32d8b21317cd920bb39d59b71450bb748769cbcfe306aeca8bcc821e485d27f815165da19ec459c135e6d3ed69c5c21bf84d5b915572c207905ad3f7583020c50a305daea5cc0500b64acb50f0ac2ae0b5ccb09ace72a095e06dd91a6128672a5ae853896496c9c5f5c147034a2b0ad5f87d63f0eadfaef47f9fe1d5a1b805}
\pessHexLine{00917013b23f0a05af89843f2d1a6e396b78da7bc670df3e5df87f0480eb85bdc9e7549a2c3603e84f85b57d08f67360111753fcdf8ecf58ff0b504b0304140000000800000021006b60ab4c53070000bf15000020000000416e616c797369732f515241434d4d656173757265644d61736b732e6c65616ec5584b6fdb4610beeb574c03042523858984a407b90c90586e5cc4695d3b70801a86b01257126b8a}
\pessHexLine{2befae24dbe8a1288aa0bd15058a1e7329d0f617f4defe13fd92ceec83a45ecee3d018104c72e7fdf866c8743c1152c3e39c65572a55d157478f779f3f17c93463f288b3444c752ddd48c3999a4a9e1cf161aa3497aa56bb77f723d8cd9852699f65202d378801e81187b1a3079624922b15c10b7cda17795f72cd6122c550b231c869ae40e435a505114b2fbd41427298cb54736504eab98011cb66789ba492}
\pessHexLine{f77576050329c6a0a6fd3e2a48671c3231875eaa51d9dd7bb59c8db99ab03e87c3bde3e3652f9e3375ae6a62822a5623c0e501bb2247d60f604b248c9c2212bb42c824cd19194e9a0fa51083a893f6752a7226afe005eb65fc25121dda20d4728c8a184fa69a0e40714359535c77c5842e61cc2ef73993bac79956f0c97dfaabd5123e007ea925eb6b68c3e2875f61f1ea97e2ffd13487e0002d84274264f0ef}
\pessHexLine{6f7412d600be85fb8d19c48f60f1facfe0f4ac310b1ba7678bd77f99a351bd690ef10620e31a743bf63a4610cceeb5427344bc09efa709c787b75b71336cb7753463d99447cd86bf6a858d48f2314b738c5ebb1d91974c72bc4ad219f2e285c930f1920e4e66d430db580c63ef5b574d781f8211ccac9721b48d094169d72cf4aae343ac379e7478ae382a196231d0392c7efc6385a12f948e1fdc19413b86de}
\pessHexLine{154a4423a726f2783ee439972c4bafd37c88dcf3548f4c78aeb914143a7e49723008729035f0e7c347b588ece9c88750f4347a4f947b8d5da4226d693590d8114a4b542ca4b9ffe76f50d88070ea8c6dac3bd4d83bf3a4fd11cb87bcea99916cbdab3f88bb861040cee174b7f105d3d1789a75c9cab332cedf08b410e3abdf2ac2f5fa8610eb8db4ad4dd90846751d92a6f708fb5264ced6226ecf458ec85084}
\pessHexLine{8f3a20a22077d904db34314120a62e9ab629b8e9084333633235cd18cc119e1486c57492e9206a3b2c7d614abf0898ed370310477838e3f22afa3cc79e06230129e29aeda8bc1dcfe0b6c5925d87870612a2433141b031b1304c8e212b5b70aea28ce7433d82dc1dcaf2501487994f809780f8149cc365696d912e7c5aa4d6b1c7e73639a66a82a52e8ca210db7b3d6a5dcb49292164c05f568001298f22acfd}
\pessHexLine{06f5cbfae3658c08328b04f5bab417e11226d8c03b48a8443f7019b1e9f215186f186fbe0e1d2521832df655090e208222e6f522c061bd59d4af4fe9edff2ba12386936e0f7dceca969437e1df460f202f3cb0f0a046383c6f94b3c11c3b8137d4c8d98ec348032e51e4ed3ea8daedebad0c82adbba4d2c7194a7aaf3a5c0656c44aec7f148833378950167cbaf3c83d3a9ef6f4d584d3d3155c2d2c8d830df1}
\pessHexLine{e8421e469a9df3328b15b85dbcfa79cfa20f91a06103fd311cac22b77cb386448ac91b34104955436532acb5932f85a61b0e24c908b1cf1d4c5a3b8b30987122edbf2ae372562ac51c46adc6f2e186ea21223f93d0f925dc4d7c6f0723ba4c163ffd3e2f8b37108851d06319cbfb3c79c19581d924c64d8ae3e9351e2a8efb243dc4fb0b27ac225fe2a3af1119e002cfd5793ac1fb2fedb615d076e8603bacd5}
\pessHexLine{3241eb6d2eb46de45bf3c5f7dfdda269b3be201ed3ba19bd44f3543b26d047dbd1d2eb3519875e86051de95027d9cad0d9ae34aac05621002e4002b9b526e9a99784fbaadeddc46ad8cc989b60be2160b85f4f68c5a44512a375b932f47cd8b60f3f37fdd2013859b4dc172b66d28e97b0f7d26f984a8c3924b65a6848b0a4dd4eca451180678a1321a5dd2db1c5a420dbdd9cd8ee80457ee3a6d5ed48fd4c8c}
\pessHexLine{83659bc19814bc71ac5c86d6365b8fc588d9a8889a0aab7bdba4691538dd678a178cc56e3460a4687527a5b6a2ad095101ba7e3b4538e47e313568bc4fb2ab23b59a80421e22e9503e9643ebfc3e022f62b4c797e5ccb9c5b389fe742d6eef472d9b17aa274a21a683fa59d0c42f4aefe2dd8b892a871680134e100fc193549f900758de2198f16c4fb06e2619be97e14b67d3534562800132b488042c3f2f0d}
\pessHexLine{0166521ffa69ccd534d3248d53419094807a31b45d37f3866012886896f2b9e3b105e4ce59aee6d8e54851298120306c4e9ee50aa321d707aad781fb6141f0599a47987c7db007c153434c087668d9d07adcf7b5408742bb7e5965be6ddc0b56e0ac72d32070ed54be92392e3b2496972e22f5adb425778149ed36107241c57e3295b5a97d8aef05db65947df44665aea782d61d175d54517f18dea9e42ec277}
\pessHexLine{f789aa6f6bbb874b0b5ea71d13e7872cbb4e5971a6774fd008536ef8ba0ec1007ba71b3f7a6b3d6ed34236da85d21df76a356b90c8b3ea96b956d2b1b52422cbde4f7160e4141e85547439d67901345d3809ab1ba3535f66b5e313daa9e49244134935543735dfaa63c8b7de84b6e03610bf535796685b8ea50f61c7da52ec60bc0a196ebdb3f08f68efb3e35e08f768211f984a457ee3d8334c9193f036c36c}
\pessHexLine{dfbcc614dbe53b2253b1bfd28cb96983dda97e0ea89e5310ec7e3bcd07224b68f018c3016bf7191c548dabdae6350755830a73eacdd0d8b4ad3ab7238dfd5034e6435643bbe9b7f58be57f504b0304140000000800000021001e223652d50100002f03000022000000416e616c797369732f515241434d4d656173757265645061636b696e672e6c65616e8d52b16edb3010ddf515373ab1ccd44126052adaba}
\pessHexLine{013a34859b8c826050e4c52242910249d576d1b1283a07e89cb1ed1764cfa7e84b7a946dd42d52a0830891f7eebd778f544d6b5d8037ca07eb94e09acdb994285fa3f178618495ca2c13b545cd2faeafd94c73ef237266ada32a0fe893c4f0067dcb056e41efaf5ece2e2f91fbcea19c73711b596c8b069e6e3f994c60663b1320d408a66b90cc402485cea3846a33143c0a6b24f81685e25a7da44a4b024417}
\pessHexLine{90c1e424917803e4e21632784b23c12b6b35f45feee0aa33d07ffe96007c82a284fc39f4f73f9ea5055b3915b0ecef7f0ea52acb2a4f55da0068243b90e55bc6ca0f87d456b160dff1303e3d0eec03d71da6cc219759c69a4e07d5ea0dfd528ab40eec59165870944d5449680eebb0194817711218adfda1df23c806a5d120bbf6475b91fce06218dd0b5209faafdf0f70c2fa909f1daf3dd36896a11e4fa3fb}
\pessHexLine{6a4374cac84e04654dec5aa9500fe31aa56314b8e622c4c9dc8d4ee9dba741617ba8687250f53e9478161c715937ec1f1fc0d3f38022ba48fff698aa9a4dcb3d50d4dc2c7167b8da191e9fe58b73702b28087b9ac61876f61751ab3c07dbe09227c98b220a95f0478043344f24f85fe95138a3dfd710b1d304e97dfdfb09ff02504b0304140000000800000021009e5c097cbf040000b10c000024000000416e}
\pessHexLine{616c797369732f515241434d4d656173757265645265676973746572732e6c65616ea5564b6fdb4610beeb574c6fa445d368ea5ce43a682b38c8a16952a7680f8220acc895b428b964974b3d90f45614e8b540cfb9f4d0fe2dff927e3bcb8724cbad93c2b0cddd79eccc37dfccaecacbc2587a7df3e64dfc9d9867f287c2a4af4db134221fa83de18bdddca8749c89aa5289c86eb632a9ad2af4607071fe0975}
\pessHexLine{fb64a45c8bac164e466261a5a15c8aaa364a2f49602b4d8dac2aaa2b5951a12555b63032a50dce1d94d03672a92a98c574239215295d595327ecce4891c2085a42e363618a9cec4a52521b23b525618cd8e190749014a5827f65a19ea594c82cc34adb82f5a5ce8459e2506f30970b84c081b8205d5008b1ce6c4ce717032d72599522911e876f6fbf1cbf7cc919c9f4b689b51a20284dc700f6b08c0bec2a2d}
\pessHexLine{acac06bad0499197b575da54c9c4c398ca4593e0db0d691ad1dd2f7ffc8c7faf4a72ebbb5f7fa7af7118d6489f4d88de51ec4c68869feb6734e155143bf7c2c8889753af278cb2ab5c5a9500402863972817161063bd819077a09914807cdfe1b495543243b47cdac179fb7f9bb3a7bdb77277d2d95c595dd84347553db74624b653025b4e1f06411f5663755af39ecf1c955565b63badde4a3bf554ad552a4f}
\pessHexLine{2b7b59a76a642e944e41e207006ac49d41e63ac1e9e25bfe54a37d4e1a76980ec05e5035f7449965522fedea802f81e82813e22bf08c1261ec75ef7efbf39246d734df218444b81e146df1dfd13e97e4d621fa8db0b09c557592d067ac73cca3c60bbe3fbf7a461546064df8d0a9a7f45ac9cd61846b7c7d0f1e158682af94c5276d42176ea02079aeb40fbd15b970d7131563aa342ed171e5c3493fec7f44b7}
\pessHexLine{b5a6e0be2cd0c34f43c8af9161262d6ddd992276830cee5c02eb10a2bbf77f79dbb8583c8723841a57ba483a1dda865103380d8714b87e4509cb0c23c04ac4db96750310e5348c1799b0168303ca9366f3eefddf7d995da633374ee547e5cb34e3d802c64c20c698dd5ddf8f3d384a38ec78b2a8b5dc5a52574d799d42e41c4e8f224d0a0c8e8f2acc5e7cce0968fae44c0f9f7621acc45ad20bb73c60be80c8}
\pessHexLine{c784cab225c71531f05e67d660ec7aaec8e552780e359714e3da8ddab79af276e5e66d3bc65d4639ef9c089ff71f20561e72cfcca2196685bb5766d1daf50c98b48e265ceb4ede206085ca58898be7d8c8e023f316a24eb0c085923949978c33667d5f65d6c459ace8b72296ba81288743bfcf8b03daed31aec32328f17500c863a9d74557f6f42b0fb9d6d519e3b1b9ebcb7e2c317240cd2c325eef21456ad5}
\pessHexLine{4295ac845ecae33359e998fd6d143336341b9aa855d4f7daf48a8feae0e869fdbfd03802a2e179f0e42c1f3e0dcf4a2640f538243ce75b7f5147fe2622efca5ffc5f70ee2ef47b88f54dd5776fcb2f96e17902a1b34233f5db63b70b37c7b0ee9721d813366cfbcfa2b0dede4dd59767bf9f4589a7567a986ae4ee29dcdc7c51f9dbb5d60bf7f26ba1216191eaf8aa9d0117e7e7342e6a3c1add83305348cba9}
\pessHexLine{e3ed88fed9f06bb47b895694fae72b5e5e95db81957f60f203d18d93528a1f3f709440c405d2fd7070a5d5fd260334f36841928badbba9f8b21a5e826f7ca893863d57ddde6c8ec4d2473076e4e32e79dce6c3cb0f205fa1f1809a38f3698be9c9d6f48c598dae1b165d350f0b2483214ec17ce7ad43a80f5057f7fbaf0fed7f00504b0304140000000800000021008da3279d630b0000e22100002400000041}
\pessHexLine{6e616c797369732f515241434d4d6f64756c6172436f6e74726f6c6c65722e6c65616eb55a5b6fdcc6157edf5f310d5098d46e18edca015c29722bc9b604d889ad4b5c20824c70c9d95dc25c92e2452bc531500441e0be1505fa58e4a540db5f90f7fc14fd927ee7cc0c2f7bd1ca0d12c1009773e65cbf739961c2699a6485d88bbde8260f73e7f864efe0cb2f93a08cbcec44fac995cc6efe9c646f3be11d84}
\pessHexLine{a7be17c9174992de49f5f45afa651126f172aa232f1a9dc9bc38f10ad9e97cf6e9efc44102ba3ca42dc22b44319122f7a669243311c685cc469e2f1df19454c47a21a7692103312e659e0b2f0e84a4954e260bac97b9cc0d0729a6d2cbcb0cc4865f5ea66914e2c528c9400669ccc61167d8e22771912511e83afec4cbc6e0946632f5328f554b468a31394144615ef4683997d91508c342900f056911cabcc7}
\pessHexLine{8a6592d4e9d0ae197c9ba73084d8e4a5ef436a78056ed2cbfc8984069f7ed689a1b3227af5f4f4b4e5d4835ab72495b17822e35cee87fa612f1a2759584ca62fbc99382ebdb828a75fc7218c9c9e2611e9757433ccc2a00a8dd06cf7332ff627d8a5b8b2c48a68bf0cc6b210cfc2382ce4de5046a117bf4aa29b3899865ed48993d847e4cac21b466488cf31673e079107f3e0a84e2e0b374959e4d4bb3e82b5}
\pessHexLine{c5507a452efa9f6fd27f9dce959785ccc19ae522c9c5b67801df8adb1ffe610beb123ff9e9fc2bf98dcc127179d1d84091c5fa87bf08eff6c38759deed2679cffbe2121bf3a9174558bcfc826d82fb7c84469ed146e75592c278568a65da0d9e410617b25071fbe3df45ed31eba532c3fa06be1397b66d77a204268a382914af4f64147d22761f83a913c9785c4ca08f7e5aa06518e54c6e2dcd3167eabd853e}
\pessHexLine{1698dadd812dfa8bf24ed576eb72fbf6877fda6f2cabdfe7a7cf1e6e42bb4e2047265f84b56f3cb9bddb1122425c339df678a3cddeb79d6108dcb6143a296353209c20043c0b7fa2dc262e05e716b9da0653cb6a2578e53a272b63b3c37646407132934125df7628cb24e49e5f8877be81cecb34dfdeddea216a5e18cb8074c802bceabf5796e5332953658df5151c72250f924cd64273a4150c90d01f70606f}
\pessHexLine{3b7d3835159671ca821582dc80c8dea1d1c088a7bcaa9d69a4913395307688a5b45c21c821291e15b3478f36e917996a42bed55203dcc4bc2a46a63358f492e60165d32cbc820caa5df0cf940be3cbb240de8a777b00c5d94d2adf8b7364798127b177212c58d100fe1ed22910c103bc7c22fd30a03c797a49afb759ab3fd53e4f14df3de10a94e5dd152b0f04bb697823b299383f2d8779188fe14490a1c64c}
\pessHexLine{0509bbe8748cc23a5aae66611d1a245b11a7aac2eea1ad65ec3208cf9024d19edae998ea6fc27068545f83843b99ce6f3d5436812f59a5577bb507742cb5198d0593108b2b948ce62d6cedb1ce2b3571e525c1c44387bba15e36cef6b2f1edf7df53e4632af142fcf2b390d79e0f273650e0d29fed146805b95895c2daf9268bc1ab8ca178a0d479c56d5206dad38129180bea088b6ca22ee5da3b6254c6f2ba}
\pessHexLine{10d720f33d6adcd762862e869fdfa1cac592aa9bd2b756c42b92a98182e330699ea0d56735f1aaea8516390e318bb86d631a41cf6ad4717e5798534843a73944a331c5a4f76b90a7eac7aac2d064383f5639bc1521a2b9c33068628fd7ef833c553596bd5765c9ac701153e85bc9754d093664d4dba908bbf8773187a23b0d5d41c1e575c59a29c3e493db1fffb6a2cd56959b4ba6edf42f96a0164815e9eee3}
\pessHexLine{575932f486210d7fa1af473287074f8274ca657c7177359d3506dd4a2cc8156a2bcff03e3792a342c91d8bc978f7f15c155c51b0c60aaab4656e02380b912496c1633de0a84a1ab7a683471b5b6f069b1b0be3ba83796f8a8e10770d9fb8fb878d654789a7f1958c300a62871c8d40b6c5ba14941b1fa5c9a3cd0dcb8a31ff6c34eda8c50feceee71b20d8b2bb7dd597797eb62ecb6158e46bb8df61a0de1f77}
\pessHexLine{efb44ed1d44523ada6e35cbc2bc4b02dffbdb026055eed27651c206e05149a0c1b2f8676e387553b0b84b71ffe5daf281b895a673d4d20afe9979963dd21d1ea95235a59b49594d5142715c52a4b1b96397dbd6bffa3760db06be2a1e63d6f1ad98c6aa10ca2253719fddec0f0a83b2900b31360c8e4caed4fff699031465e13469e6b3cbc663cf46a1af01876f76f7ffa6ff3bcb110201a2928edb6eb09fef6}
\pessHexLine{afffaa66782ca383700893c67a3dedf79b07897c82b32f7c0deac11b6bc991c0c6dec1c6e5e2587fcc63bd0eb22a4b0b34677af46ff94fd1f21160e314e91fc67e540638ac92514af54aab305e18b046616bba026c70f603c04d9b83b8391168e7ba6c9abea636ac1dabc49938aed0cba8a076bf2dfaf0c9292d9c482f72f00e75d0cdd2640649372af8ee34095c8c0b85504742808c2612268871e075e3726a}
\pessHexLine{1baea9774313e2162b0cde5b1ba77af48c3009646ad860ca09150b6d0d08b576a63f71307604068db157eda0e2b5be3cb438a24b22faae1704aac0f304c3dc8e1ed03a8a4f827c25a347117432ab4f8495d81581b5eaf6a63aa0712c17bd5f459f716e463ead14dd4a602cb3355220cfa8911935e886248c4b854193fc73f705ea08e992414f3828aae55d85c50d82342d2317a35d2cc7ed802db7a96e236596}
\pessHexLine{c9d8bf51dea4d3b7ae41077c7ad595c25a59d06bd402b6c69a6715c0ef716e85a41ab1a6c5272317ee9eecd03d559688909798f7ebe53577e8455eec231e2636cdd46c87a8c16c4a187ef851360270071ac2411e4e53e417f43d3fb8d811631e30762adfb39c4c8e707ea4c2fa1a83ed6b67803f058f3fbafcb3af7f4e51447756a40505e4390764be50ac1b13323aa1ead8567d22e5dba04d98c24c29691ad0}
\pessHexLine{f9cd60c5c20f6ae1abfc582b6036a9935c85aa8fbb0eb1aad3844a2024a275d07d6e33ec384608ce925323dd2c723b550739fcb1e39e39fd56ba22aa4b36ab26a337b2101c4db8c63ca31ac1850a2057ae75154e89bda90db633d0f4add2b0b895717ed0de49ed5881a684cfbecebd31df0bdceb0a487b5caeac42e6ea44c7c46aa08763abac28b9437005fc16bd046a8a63ea730d0c89f3f282f2af74e6f530}
\pessHexLine{3dc59c9dc1aa9efed929e45a656e7dd46976ece75455d6e505b6a6653ee19eb7835a118fdd78840730bd6f87578759f40475f63c5a7296fd3f3bfd9dc75862530fb1730c8f5bd32b4e78d5cdd93dafe90c06f2f05b1a1da499abf4ddd740a72d67edb9cc7bf73dfff5f893c0a97edde3ee988c076e314b5c4c221775fbb024951e49e559c29732b74deecbd680234432e4ab3d64f0616f72d843ec007e5a57a7}
\pessHexLine{3e39a5f3b00345f1c81bd49cdb9ccc56cc5234c42e8bfe2185f9504c0e2b3f1575493bd3be592c61bfcd18a6be99586fabd3179e4dfabcad46328a94a70b2c1574c8bd10255d0e0afa0915f86dbba690c29cbfa48bc9f0b7663c280879dc901426b649fcc699d1eb05dd7f420743a6a3e54fbc18b58856acd64e05deb346846aa5b497582976f51257d1a160c6de3518050d774fbbe1ab49d541d6dd6b13e258}
\pessHexLine{f726d65089f3222bfd22c9f8f72f3fb73c4be962dcbaeed2a6ee2dc8cf336d16dd4960fa95bb8fad67fc809cb18d24e595757c55db014fea3b4d866abcd56c119eaa57d8f7e81483aa2d149bb44ceaead2fca2f2ee6c6dc7a0008041a9bf1a8881fd2b1b84a5c0535db11ab6c6a694113ad095b14b01adce2fa9ced874cd04546c9a2d197d153113c8477c7ec0148d83746ab7b0548f854b6e079b9307f6c20e}
\pessHexLine{a89bcf5a934645dc9a343054aae66fd248051ec1511992c262d6a679526b4c0ee6a30b20aed25b7ded302e1896a39551d61f59c84baba7c6146e50cc75b0f88789d7447ac11d30d44d6cc94719e6f2be3e4c9571c1dadfaf31551728249f6fce2c7a72280c15d41e6e545f0cbb7d55ed4c79d555cd7c0b1b983dee0edf90b23a186b554094d9ae11a99a9cc506ac95b5b2f0f176ec6c6dac47eb735ebfd0e709}
\pessHexLine{fb3e02e772caadaa2860bb36d10926d6dc606f5468e616c75b3b7dbe12a87edd18f9487063e85be0dd4b7b94e0bd6a302261f578171bb4eb3dd4033b1d684bffeefcdf02fe07504b030414000000080000002100fc4291b586030000b70700001f000000416e616c797369732f515241434d4d6f64756c61724561726c792e6c65616ead55cd8ee34410befb298a9bbde3e955b29cb20aab113ba31969870d19}
\pessHexLine{6ea328eab42b716bec6ed3dd9ec459b821045724c4712f48c013708737c99350dd76bc89368384c4c1725c7ffdd557f575645969e3e042f1a2b1d2b22fa7179fdfdeeaac2eb89922cfd0bce18dae5d24dbc06b699d3652f082dd28872b34d35a4dd1eada08b4af51684a89a2e7e79fc08db2150a072e47406e8ae65ce8a290566a05a89c9168412f83dbf212a1325871831918bdb6c0adf74425725b7b63a1f5}
\pessHexLine{435d3178ab80432edbb2064b2e9554ab2ec750a90759559831387f1e292a6b2b2e102697777747bd5d7a4091ae50c1893ee0291a42a189d17ac95e4be1a8156e1a98c847ed2e0425da4869257459d58e2f0a428321288a325c82155cc1bb0a46b0fbeee76fe9f586c884f84a2aa8e0ef5f60aad709ecbeff09de563e096eb97d987069bc8f3222806fe07e06e3cf20a653301d24c114cf53ea3e198d36d6fb4a}
\pessHexLine{ee44eef9608174584b97539c8fb49a68de8402edcff445d2b97c41ef28909885d1b805bbb12f21766c903a363ca3d88848d7447af0cefd780ffa89c30c4e7695c0289c1387aa3e2e6183b17fb3a554d91d817905f1b20e3e0fc3c31fb60d10253ffc769439dcfdf8eb8b6721bb40b572f9d9c0235e34740655ab03e5ed4674cd537fb2f07571c3692377ef7f37cb225d346069ade1ded79eeddeff1122855636}
\pessHexLine{c0203a654e4901b9e0165bf3019fe503c80e71b0ecc32e8985130338e0b9fb86709a3304599bdef6d79f07b8d2cb54e66c303bf48a9cab15769cc4b1ece79fecc989371fb849ce067d32b495b5225c5df9d94b20fa57bc87d86fc97f0139fbc8717846ea77a20334f7d5fa43a3476e6490ca3b1a97eef7a7dd28419f244a99d578c54b59346cc20d89daa1a1d9faf804e22d050976258d7549d099a13d1a8d09}
\pessHexLine{102df38ddf0cc14a2fe5da7e81b03db26359b9e6831548b5de71e24a608b5a16597b286cd9803df202865422a3674d966157c2f6eaa1622c6ca9d3bea7c8efbfd7d2de6ce516cf2c1b1eeaca4b6a4452a216046cbd4a0e2e976ea16241aaa16ebf0abc6d3b81f4297e033e7d2658c11758d8036d7874f327f8d83bfe674272fe8870bd67a4bd313ea62544593fc7236ec6fb1eda0eba7da390f449387e0d0dd2}
\pessHexLine{9d825ee4d784ca194e7a8e4f650436e7f8f5bff590a4afe6edcdd089ee787af1a941b72398ef1bf3cb08d7810eb386fb0b6378b3d7429b90daed0cb80345219d2c5065fe79ea8feb1f504b0304140000000800000021006e57f5d79d0700004a12000023000000416e616c797369732f515241434d4d6f64756c6172457865637574696f6e2e6c65616ea5585f6fdcc6117fe7a798bef1a0332dc92ee0a85103}
\pessHexLine{49b1d12072ac582e0224508825b93c6ebddce5ed2e75770d0af42128dcc70648de82f421405ba0efed733eca7d92ceec2ecf3ce9241ba804e328eeecfcfdcdccef2cda4e1b07278ac9951536fbfce5c9d9f357da3179e21c6f3b97885d12972d93f2b9ae7ac9cc6e89787861782d9649f2f0c1afe082a154ca26a06b78d5706d780b07d923100af892950e6aa184e330ef99727d0b96b7f8204a9b9138744697}
\pessHexLine{bcea0d4fca466bcb2d38ff960c4cc17652380bc24dc1718b4f85760d344c5e733b8596338b372dd446b774a7638657498d56b5c173a62ab8665254cc91de85864a5827143ad532fb1a3d38d3c6f0d2296ed18805adbc752b660af508d5f50ee3a844c9a3b72e065870a91774835100052b04fab9f206adee55e51546e10c1e3c4c146bb9ed58c9e1e2e9e5e556329f2e79d93ba155a23baec096f851c1a998bd}
\pessHexLine{e8b861144938f8982bcb4f457c3891336d846bda73b680cf436e7faf44ad4d7ba9313d062e06c730e4f24c2b67b484cdb5338df5b5e2addde8cda961aa6c48697cf1c2889940103ca78c61b5d1a9012289d2aa443dbd6385c4b4612637eace24b356944c2696bb5c777482595fbee4e5c7bcc3223efaf5fe7e925c3323fce55482812338476f61fdedf71348e7f8a77ffaea33fe25371ae6574952f11a33c424}
\pessHexLine{d6f3e818663de6f9b26c1040a4e2f0eb546692ab996bf64c7c984ce2a505e71d19c0c8d217c19df40b114a9fcabd3d33994c506702a87f50984653e8db246b5907e9ad4eca58f82419986fac51097ee761fa1e36c17067565e2ab81974c1932798a101722395b9edcbd2ebe052a2fec7b0feebcf703b74480b46e7c38917db9c62a4006943699ec387b03b7978981e1eadbffd71f2f091bfbe313d0e31fa8b91}
\pessHexLine{142b542b39763dfde5b37511fb326b036c3ee52b2ceed1315ec07b51fc19893f5d926ac46d2d24cff832180a6f9fe9de086eb2b6974ee05428a9df6a0aa261d71c9a123d7d26945b753c2b99a962a9106e1a9b61957de29b990a09c7bb63ddb80f6016f0d558598e4d5e4dbfc051a01767acc3fe7c45a0b55989cdeef28536957dd771a71739abaaabc163ec3e74791f33ef63ffa4e24c5eb2b6931864083d47}
\pessHexLine{915cd77927665cab4623226b2c5809eb1ffe0bcd7c137b411387c2f705ba33b67831ea961cd577580f8fca1a75e9c2319c2eeb9ffe793a6d5ade4e9bd3a9d4d346ac7ffad7ad66cb1b66f3324ccfdc7709e4f84b41797706df665a571b246cf54d04521ebcf70802823341b699a3e3700acd29480d8d18b4d586cf3d223f78bcff28a0f2e0f0c93efddc00e7b88d7c538377257338dee87c0863f002e32d7066}
\pessHexLine{520c29cda00c5fe4d8f1947f7c044ac884328ee595abd0b0396e94dc3502ab9b04cc446dd33813507b9b5bddf22b60ce3b8f720a2774aefa96808f739586f11d4dee13932e5718f18da1115ab76054f55ffe7d81b0e295df0a998ed31a77401fe68dbf81b94d6f0ef8cce0c059aea8c783bedb1d9d2db898358e8e5a4eb2d83bfb9b3e19a70297afe526cca6ce13074c64dd2b60051cff16fe1f1759812ee6fe}
\pessHexLine{1723ded81d95d01bc403413b0e3a686ea0399f9a5a46148f8b9bb54136f0941d101d41f334493a23ae9149000d781c087f40e823f179bbb47ec681dbd08e997f78f835dbb4de374b3b5a6c7f0ab9deaaead2d29cbdb16f5ff62a1b9e2f983030680c78a6a1d9b414511ac85268248448d89619b52282bfe926d901caa7b7f95bd62b6424af49cd72951d644895e8e1901ee812d2bb0770825c49a3ebae317ce0}
\pessHexLine{65c031d10251a2383215adb01a449bbc03bc7a80d9d566050b3f0f131bd888a756c20e42e097418fb4ea298d6740a7662815f5f7030ff44e43e1f1e07914e5de20acde23ef37f6eefba67760013ec171831fef4c5f249c080e96cdb80b7916750ce23c148b56eb638a45451d63929d5128f1baaf94ee1dae2982a4b47c2759cbbade36dbbd1abccc0e868743aa7b3a2014d593ead18cf1ec36275ef85e690c80}
\pessHexLine{dd4d02a2ff6400d66ffee145019ffe8c409ae2684a095878e5ef1e582402e9facddf40acdfbca1a3691a6217475f624a883fe18419091cee1058ffe5bb6807b61cb87f58513917be947e1d0f591f0aed0f6c0cfae1e18656107d0abc69734aa29f319755e29ab6a8e5b2862c1b6e58f147cff9529477ec35aa980cf7f6fccbcae86ef4f2785b7181830dbf7921e7450bad50399fa3911a3d9457bf010c6cc606}
\pessHexLine{4b3871dd6e43e4ee0e5363f5cd4d6d5de0a1558fdfc6f2d88621f5b7060a5ee955ad65459d887f545e258d81b806ef6996dc76bc1c75cc860e9d6328db8d73bc9598d4972d974357450576d5b6d1ea39e9f25f18f1f397ff8ca7fa56cf45d632eabb206f387d49cb053485987984950d53338e301ed588ba1997f946865c569cf6cc47f9f4a31cb78c7f4dfad0a73b3b78201e5711ca71a7dde6f8f13ceaf3e8}
\pessHexLine{1a952e1e85500910bbc5c37987a3fd60f02e18bccfbf618dc7458e1beb1d8bfc6d576e20097b7bf01688f7b3907c6baa45fa43e6e793a839ec7774c47fa98f2fa97d91642044ee501de53ccaa4a8a967eea5230b3f1c8a8136fa804aad66e6c4cc422aec3b294d5031895c927291d3f70255e5211568643221fa318e2436551cdcf1e55dfd14767768274f8e6233d14f28779cf376f069403bc546794812f487}
\pessHexLine{feddf75f12ff03504b030414000000080000002100a49b564e320a0000711e000027000000416e616c797369732f515241434d4d6f64756c617246696e64457865637574696f6e2e6c65616ead59db6e1bc719bee7534c03145d9af4da14ec02a5cc143a4491011f5449768118ca62b83b24575aeeac667645d24980a00802f7ae2890de15b929d0f609daeb3e8a9ea4df3fb34792a228b4020ceee19fef3f9f}
\pessHexLine{d6e134912a657b318f163ad4eeef4ef70e5ebf964116717526b8f227bf97eaaa15ae25135c674a04afb9bed2eb494ef9cca2e4b45311a705e5c9176767eef162a8c2e020e25a873e8fbe980b3f4b4319b75a4f1eff829d4f049be65c58ccd3f046309df254b050332578c0c49cfb69b46032f685cb4e78108092c7014bf9782c8296cc525f4e85665c099cb8147e0a82e182a580f6659c2a194542b9ec3d8f42}
\pessHexLine{9c0c0225b406bd30920843a7f954b4fc4246c08c439d0ac51225c78a4fd96c12fa133c4e33156b7342095fde08927a0ae3b8ecf193560c109d705f58c5eb863e0ae3a0d25c262266f5d7a75054a8577c0165d6bc3833a0abcfd91dbe34f8d6ee2553567ae0404a1584b0356c7028622df6c3d85eec4563a9c274327dc5674b4fce79229865b1a407540b53b1371451c8e313192d62390d6143b2c1899272e41e}
\pessHexLine{863e9173b568c5f0a29c2659ca8711ac2efc0aa794afa545eac9c4083de5f363304d8782a79afdfa29fdb55a375c8506c099692635ebb3577017bbfde1a7367302dcdaab095d06b77ffcdb4cbb9188c7e9040fe5151e0e79c4114ec1b9c0316004030826da35e08fa0d202dea5b738765da07e7823be124ab2eb0be690f7f1f8d3f78cdf7efa34d39d8ed45dfee2ba0ea4a73c8a4075fdc238eb000640188973}
\pessHexLine{7aeb9ec804ae339a1a4dc04881f62bb8945de3465f8509eedf5a633894863961bbd58a24856a2c530bf0d9deed1fbeff8c0d3e67819cf2304764005aa1f47952d06ae3d2039ec0704bc7da2be744149943a53da16f7eb5427b5870580d5bd7978128f9c04bf0c94776cd14237d5790b488d661d96074f1d666fcbd3822f60b1c2400b207d1d31fccc8e81217c6fa417f006faf5a6cb441025bb58e223ebe5f86}
\pessHexLine{64b2012899702db6c0b85f98936524d8c70422bc7517ac0a3678cc54e2351e5b41c90a904cf3f10627b7023132f51dfd83397304b955609fa3b3300ae5369e9d6688fa75d1cffa8316639148d9cd3d642821294af79dbdcacd1b02b3e1c1e66c867a0770c6be6554154899db9fff4197dd0f17b73fff337fa7d17418afec556f9577dacb28cf38200079e3def02803aa21efba5419d1c4bacddb8b4ee7c64d15}
\pessHexLine{3a00f136762b1bd57908199cb8a84dd0d6d979e4f43a750f9a58a0b6e086b14e55664aae6671bbf3bcfd681bc2ceb34771e73786b1f695b16683e5033812526f873aff63869a939aae6f7a816ddf11b5ff74a264369ed8fe5d6bc93c4077348d964431a4867ba3ae56bca941ab4033e7a0e90864395916b1b3129e6de69a69a353ea898a874a9ba8f086db4941226ad8288c301c78433475f6cd1edb8731ce17}
\pessHexLine{89f88e39235ceeb1db1fff5cd4ec7db0e3f410bf232a11c5fb7d29014da1e4a4d485faccbce60360f0b61bea33c417e580e3d8486bbb96ada16bbb86f9680062b2c270012835631f2cdb9cd4a3935d82bfc06b9f9ba98738e1d08b5d147fcc69ec83b868b5c2d88fb2405485828571ab50374f534f27c2bf3357ad2a4546df19faf3b60dfa81a1c70967fbccac2c402cad05f2e376185bb8905ccea083296686}
\pessHexLine{631bfdf9efdb0be74b9d626258ca300a83d2cc54750efb036a70b8cbe2918c82c246a59927b0d2c36b4e55714c1c529150a3a84bd3ac3fe1310aea3308e7ed165c1b62ee32787bcc6d85aad527a3fc84235d8e49873baa95f5eec69295a3bcaf50aa1e41a959ccf19eb85e07b4da83eaa847848a717dac8ea89aaf696d14f704bd11b25dc73c5b96b4aa0e98ee13bd49caa25111586efb4333b8d8a370c31625}
\pessHexLine{cf060e4fd95925d45b44c6a10b7b0162abba59465fcebf584e3419e3f62fff666fb889282f129efd198121eb59d1650e2595b9ffcfbf0a6d9c87b7ad2277bd3c79a9e01cbbbdeefb8bfc818d5aa75e1f3dc420e52b3b6abb7a319d1652185b9c925a24fe348b487cfc3067491d158e27a97d5a51592577d8db367bdecead9bdbf79c308fdd9dfcd9ffa22d15838ec9b82698874768b4c68bd445eb81811e671c}
\pessHexLine{d6794e7e3fcf0f6ec8d77c14425d2a669a9788907ccbb0933a69845250ceea5e82b93b16bfb2a95eee63ee349c8ba224be3183e0298fa16804708b445d08e97539f8bc3ac55369bdb2a1140fa58a99195e8b9a657c6a465176496181cd081b5166ee693b314a8115cd246a7dd15d4ab5b68b6ddba7dd3cb8bf56431133012c77f056d9b5e01bec99d440498c6dd8db1383664719511057eda4d105bc87398ad2}
\pessHexLine{05b2742bd3970a7b96771796ea2ef9b378b52ad6458e79fbe39fd62e46f4736fc1cc25272c9e24d182215870c893234fccd112d25d8c0229341c83c20c0c3206d587950f06ee14fada235dcafce2ba19680d6dd6095c09629ac19e1a6f0e68d7b2c12904b698a7ec72c92a6be3d99f08ff0ac6d818d2dd4d3a9a898a2464bddd82f57cd770761a03d3fd91477347efc2a6cc0ce5ff8853b96e0ed9ebbff4b829}
\pessHexLine{ea484e1e779a434b6c5705d4a2fbf04ecda47c8a09d71d1558c5041c57099594df76e88bcbbecc62fa125713188356f9b8c6b79e31effb83e2d3883724d2fcf9cbfe607d27ac31757b39f17993b8668e75d4074dea9ab215754efa654dafa63149077a81b4f865be63bd340bd44bd4fbf7d88e2cc0590da0b060e36871920ef5a84595735e4573def9b25bdd1d74ceccde5778a1f8744555350833724530283f}
\pessHexLine{c83ce93da5cf4613a9f2a562e76b67cdd79a361ad8cea3eb7cff30bdb45f7dd5c1cb92b2d3a36f52a605f799ac51cc6a141666f2905a7b8c1146aa45b13890f132db2bb604b0df17eca2ee642e8561fff687bf92664e3d89a8179b178f9c6bf3fbb5e3f47ae6eac9b3a7663b60990b621497fd30a5c18e2423703b7895eb43868121e5612c021b43bae4574fb2fbf815d9608b6a9607ce253d9f94313bb7b73b}
\pessHexLine{f9ed906e6d6bcd9f607bd85015ca18d9a2f6e45154868c0906eb7044e565971612dbbe88af19d8d62ad6cac72fda5ffaac07b3185aec06918b6734b7a944ce98835dc604bd379581876529cd5b28d2519b8f9e2088a59a7a71362d51cf29b6864d2fd76a5fcdea862bcc636c69ced27a3edce4e1fcc04e75e4b5657797bf3717cf75c2ec185f1a6c33759a487f789728417c53839dad57da2a545717db4a541b}
\pessHexLine{e73469935fe032779a2823709bbe40d12e02e7d010c0f32980467178f782653a8cc7ac36a0637e40e8c4626c47750a8b0ad9be61eba4c15fa924ee8d9a8dcf31a52aab4fadbd4d7ab1ffa7980d4e957c5c99e6e6acef5c6476bd5529dbc9c323df2e56e26ee0d12a016e05e377304a3618bae809f13b2dd837a51ddf26ba3fd83a2abacb013e5837537f67827814e573d5bbee3b2abd2617bd5c827c18aa6d9a}
\pessHexLine{b53d33cfdbce4382f5a7f63dc5fc74c5c7155db77420f6c72eed90f074e1fb6ab34451411a915602d3b4304db819dd56d15c47833ae573ef238a5581b6dffdad67ab63a92d48565d78c7b6d2d4747d1b39ad3e32114635dd2220ba240f86f5da8edcd89a5db77dd16a9aa962b2ad995edb446cb504c635fcbbef7f37ff0b504b0304140000000800000021004f7b526c10090000fc1a000027000000416e616c}
\pessHexLine{797369732f515241434d4d6f64756c617250616972457865637574696f6e2e6c65616ebd595f6fe3c6117fd7a79806288eb478bc937306025dd4c0f625709173e2da4e0e88e1102b7165b222b934b9d49f6b030445505c5f0be4b1c84b81b69fa0effd28fe249d99e55f59b2e587f62058e4eeccecfcfbcdcceac238559986c34444ab3cccdddf9d1f1e9f9e2abf8844f64598f89f2fe5a4d0a14a7ae1464a29}
\pessHexLine{f22293fe9998ccc2e4a6d77bf1fc5770b95090081dce25c4e53e2c429dc83c875c8a6c12c81c54821f095a8c23e9c26520611a66b98658e433889037efe92053c54d001a37733951895fb23bb008542e2145c9e144680999fcbd9ce81c4985865cc4125416de84a82b0b74e1f98b5e82cb792a2612ce3ebfb8e8587a26c2acb154a53281f6f6b914beccde8a952af4860d38598db3b07115bc91492e8fc2f2e1}
\pessHexLine{30ba41657410bf158bb6ecaeebe03812798ed644c74a653eaaaed14b188250cbc3b18c42919ca96895a83844a3c882b34ca9a9fb269cd099225bf512954c549c16ec53f258634d2dbc974beda994d58cc5f204fda9c752a0eb06072fe9df1ac1b99cbc91a90ee063dceef5e6220b59bab5c010e63084b72106edeea79f6db07c7c354f013dfa777ff9fb22772399dce80017d50c17c72212c944fa9712d95086}
\pessHexLine{3f42ada5dd12fc1ea972492983bbc8765b49bdfa4a7e273305b7d760514ae1f2871f41dc7df8b0c8fb7d953be2d3dbb6a03c16518454b79fb2bf8fd13b99d4f29233ee4ca51840b6922dc18332a4fd0e030b282552e82b489436241fc928fa0846bf81da1e3caf7cba471b29352bd2bb3ffdc81c5b01e566457936f8800e43f7bc875b20cb8ce6d93dc999bf49aa494237c3af4df27a3d5f4e6126650a5652f9}
\pessHexLine{723882577b49ff13b35982cb5ae2f629e1af74c970d40388a486894a57c483e89921993b70e722eaf797ee3e3dd825952412ab361f23a010884bdb766391a66897f535e715bd8285e9ebbbf18cf691df926880168819cba88a1eb79113218ef9ebc3d535fc615225f1d7693e1c914eee44e5badf04e563c708913ee62da208c91a693f1863d1541d268571e9108c4a60b5edbefbf35fa141b35591b0d349f05c}
\pessHexLine{662bf79da9680852c34556fc11289b29404d988556315829421df1cffbf6066b063f30bbf118092863f26082c0d2984499d4753d1fe38e438a6ac7e007e5d93dacb952653206ac745848d03fd6a3696abb8678d4f58f29d5545981f396341cafd0ca2299aac867a5b7712055b680abc6896489678e71b623ca105c2337da7c93c1e0354c8b442e35285a13142c45ad28e8c44a2ec544af45ac3c0c5cb71b177c}
\pessHexLine{03c8b11762f78a5670d576ae6362e63492caecad346f619fd3f4feba01caee9672f87518cb2fd004957511bebfb75dc04265b39227e95b07580b0e6c030f844ade95b35d0a11d7521869499d4169ddada84d1ca922f131675abade7df847bd6c4ead32848ac9b7c35155cabd315195ebc7c3d1767d5a67bafb25c3e5ae0c036430a970f7cb3ff9484f4d7f8d5ebc24077d8b0e729ad5e3bef50ad73eb1ef7ef9}
\pessHexLine{57831a8ab7c8a497cfc2744339e5e4b1b614519bfe1672b4a1b493b8dfa29f962510abc24a2e7c44e67a81c49e7cb0c7e5b0ffaaf6772070543ba90abc97a772b2b9ca67728ac595fdb33228b87a48dd6be7338ffc63d07ce2ee3b342d94ba7894ea88163a27cd704ac9f4caa1b3aa97ebd78066de081a2a9fc33b45d32136399c1eb110a11c95ad1c08934954f8343f1948d193ae87c912c402b347e26cc474}
\pessHexLine{a18629665f6ba84c831517627cc012c1b36215d06a5cc13228fcb0a04cf647b53b5f0c5ee2dc90073817d3383384fdefad0d13828d4edfdfbbb54da8223925d29a0e376bcafe80e690f026200ad5a258b4288c9860c7da7c623c55651f21a2e066b1036f918b1b098139b0e09a31bcfbe96f648fd52e3a944ebcb167ddf2f7f7963518f0d38b572f394da1709118c7faa350e7c8df4e9b0baefb18e0994bbad2}
\pessHexLine{992cb249efc25defeb951a65b97a4c832ad3c344e3045994a5e19c1db189a1aa1d4cb053156da9705e729f3ec2ddaa9e1bb88fd64bef363755d3d7526782782a7c1f54c8a636378401ba8b0d4694462eae795859b3542dc0423073e1f362e57bd8263598511bcb638ed33013242a8bbda488ed4a6a2a5638abd56d029faba0ccf6ce8dc3b94488b253c645e4e1a9d750e404437a45057875ea612b4ee48dc7d8}
\pessHexLine{2075adaf84764993720766f5b95c8331e40af5e201a5997a543bdd1fea5b35ac1f1eaf1494a8af21ce0a1a80ea4a211e302cb57996ac94dc7d08eb5ac1f96f023ce7747a9a2083605d4ab1e61d0c5ff64dce103ce75d781ef122d26fc1dd69bf99ab6b70dd1bb15a4356a981c1dfbc7c6bcd5173a73349758731e71b32837577283184ef7bef313f9d3a4bf090e685b6aecb2338425c4e5f92c5655efaad932f}
\pessHexLine{9d73ec3498e921da1fea5587312e194f37309e3ec05801ae06e51a2fafd70dce30d6b3c7063c923c6b50799fb96d17ff243935148f1cb286a240dbec117206ae80e7a0d44659d396ef8fb6eb21e2c47bb6f562d7cdaf668ea8405a0d2a1d8a94c575662593c84b9ba7b6c68b34413d69b6798abff98877788241c568f783faf367ccd2cafcca573363dbae923abc81f93569089cee2468ed92387bf87a5bc9f2}
\pessHexLine{b7e36adb0de5ded5e4de9de4ba164fb35c03480f47a5e49b5cb630ea19112d8e69d4f6f905fb7ccd94512c969dbb7ffb851cbe466faf39ff7f62746954d7c49276feac32b0998a3ff31cfe54e802f8cfbfd95fef9aea8458c5443460b708b806bf9bbab044e49cb88312e99ebc350c1315c77831b59b23da7df6ff627c5d59306a5547c7f99eef502db32f1cdc47bd3dd332b9ab97e5caaca0153b7886061539}
\pessHexLine{8dc0b3f990fd071c4238121b7f0c2987595691a8c64f6da7d63d91d3482dd023791169126c3787ec57c3c161ab1a722b340af0de97b4c7d383d766a1926486ed91e0affeb8ae36f77187d68e2bce533e886a268149ac4306c63bb6730e22458e7e463d248f6fed35adc0b6c735cf46007f499cbd357c946249ea802906355e36638595c184c4dc6e27c521b357d830d3472012f43e5ed7f1c3159fed7be0ba72}
\pessHexLine{de6b77ec11cfb4ccd896f7f4f91ffa982c4fe632d31869ebb58ff7487d6bc7df724cb5ac6cffb963665ae401d795d7108589c8cc8c864eafec7c42d6949237dec0cc6914c93a8e54255a713479da8a5cf993208b7add65c5583b1476bc28d4c5614b6db0287c9eddc3bb3eddf7fdc7fe9fe7bf504b030414000000080000002100133e0a446f0700001116000023000000416e616c797369732f515241434d4d}
\pessHexLine{6f64756c61725068617365576f726b2e6c65616ed5584f6fe33616bffb53bc2db08064a96ae2a469c753ef229974314066bad3d8c8001dcc18b4c4d844645221a9b8c9a9582c16b3b7bdecb99702ed7e82defb51f249f6912265c9963dedeea9c81f5be47b3fbeffef516c5908a9e19493fc5e31957c7d79faece54b91953991634a64bae8b10f925c124dbbc99e099e4aaae96b96e9c56b216ff693bd5a1045}
\pessHexLine{2d59ef938fff002f98a692e420a912a54c29a4a2e4b8a4405c83e014969514b0629a53a5a030fc094c161466489a0153bd42e4f75c2c19e2300e1ab724cdca946650487acdbe859cf2b95ec45072762de432bf0771472502e8052c295125d2f74896a1148aaa18489e8326b39c82a234c305dc60594915106e41ef9828959789aa043efea4c7c992aa82a00eafbe1c8f5b365c2b2d0acaa1b975494946e50b72}
\pessHexLine{2f4addb131b680dbeb0896a98ef5c601dee213ab48db09e43e1724836ecfc00ef75b688b664e7f25c55c926563c1f05f3a3f2af80be3e8dbd319cd19e1afd61e32c6415e719d9cb35433c189bcef7194412c8bd21bdd6ef47a19bd865999de500d0187213cfefddf210c47e0453ea71c83a1a278460ae0100cfa3cacf898566daecf0fa24ffbddba25af81474ffa3c1af4dd791c69031e1d85d1719f5b40c695}
\pessHexLine{96a5956c03f8e404399f1c4683937e70f83962ec39c44937c7e70d147a47b93eb3317d0881159f8710b48e75dcb7e5b676b8f261e61e2687907489a18bd93a6d24ce102c37e68c653680f73dc0ccd170659eee8864c639539b75b8b32077142e1a7c3b95365886662aaeff088707070768a5e8a81f5c4587611f1d7615861e6fd294a372449b3b72fc27fd0be475200e0541e8b724d50d7aebf20bf4ec157a65}
\pessHexLine{625c7a55b9f46a6d8ab51154e3f496e51edfff586f549e6bae386ffc4e4d6641cebafcff6bace8f8c7bb2cd7c2c13cb96ae5c945d4f0dae3f73f8de335f1b1d37a6c553ec3ffef06fdc03c45474f8e1a84839d749f1e3f7eff9f5ecffb018215b615e3e4174ce92a7182cca750b0305fb3c77ffeb05249d5307051dce0e28ce484633b995064438c6c84f58a860de007a432adc2ee22dbad477df315fd864a01}
\pessHexLine{b76f7bb94831cfb8d0c498063e4a1ffff6dd4730fa133c834aae0c500471b345f8e0094d89c4e8a26d7a78d8e2a0796e196a4d22e1bf6dd1ae3cfa8ee683d11808351c0915d6e7f5305d744337f4799d4e395bdada842dd518e1fd77401edfbf5fa9086588c917b7681db5340d7608b75f0cde051d328658d0302c000263a33059a15376a64a80ca86361f1df504a97dd3f07b16cd686af6ac786b2e65d1ce08}
\pessHexLine{bf010300c6dc90d8980c132cc9926183bfa1f75eba2417f301e21c7eb6afd2db03a25ab9ba3ad874514bf36c79c7d8eb843c2bb339d5098e0fdccc2e602d545397cb317ba08625f88a20153e4cb1ac98cf6a051f707a994a365f98004d900303c47c8461a225c144544b0f87b2ac0303f5a0c61723d8c2499266c9faf5aef09a0290a2c0512ba8070cc970424a52524c19c75f6cf7d3ca198be1a89974d97084}
\pessHexLine{4954e961b5754a58d0925f8b7c4fe96ccf06b6cf3d85792af85cd606c50ca046a79ab69e44121c0931f02dc1da795968c568d686e8b0a1a85cc19bc77ffcab764e21566f9fbab2d6edb18cddd9059a5fa3a15bc57c5718af8f4b1784cf69b3b27bef5405fe37aa15f61ba6c653a74d3b3b11764c5c96b2362ec02f3f3bad2fda8fd6e22e12ab182ed3d41a003f6151ebaf1e20d0f55003da8ba47d843a4b26cb}
\pessHexLine{425611aba77a258cc1ad2d3dce6be513c6207ae338012e6a6b77504d3cd5c45361bc56e9e74970c1ca01a346813ddaf64f70dc1fbc5bc7b5e5194deb80510bb18263ecc343a3ed9a70d42a8a8310512dbdd111b313034b323e8f5bc1e6655dadeac2b2752f4b5638a44f6d426c153acf3fcbf7f0cfb044be10f32ee6ba835fc49378b5f29e46c97d18619e3fb56a3873a21a6249e7248c677983bc5ab36d7b4f}
\pessHexLine{8f519a16ff778b0924ee7f8325042cc30d2bf0f9af85ed8ac14ba26eaa365b372333d79dd7e66935ca2415d95657865b9060602df7b9a5492ac931a237ae13ad0c67d874049c7ba760bf31971b13a7aeb9769ce49b46980ccc4f1dbc68af2d97aeaf904e9e4d8f62121239b7b7aee108874528b4c96f85377bbc94634d7f731eefb042ecee8515f2145b00e599894f5fb48ea220a386526eaa11364c149db842}
\pessHexLine{e4e2c7b334ade622686fa4a442e9df59a4186eac65381718a1471d9d2ea9b73b013499cf6986f581ddd12fcda552b9e8ab61d1b6ee025a8f4115d3696a98ce58278bbf75b6862a7b6337ba75711cf73ba2dc73d62f0ebe2e09d7d87e303409e334bb445fcb355ed07ec3908852e3e4a0ea73c2911bc3b65e64206285b415df1b995663e1929819294c2d9bc6d3d896cbb8ca40ac4a86f1c339d8b8158d5cadda}
\pessHexLine{43bd769d657a6e982a6f4c57e66dcc8659610ae3e6b5cd15162cabdabcc672c61bfdaf16f98d59be716c23dfeb8c3ff850c26f604407ae491a418893c421c4fbd58a4d8b8a1fb00c984e199b59d63cbc855261cbdc5904771aa5bb0c9a778a9c9a08799e1cbadef5e769fc1cebeec6232eb8cf81ef7176563a9573f3a6ea979f4338b3cdce8e4aaed45599b97e1bd4985ed7442e17fd4b9f9aa687d6377ffbde}
\pessHexLine{41fe17504b0304140000000800000021008fa124fed20600009811000027000000416e616c797369732f515241434d4d6f64756c6172506879736963616c53657475702e6c65616e95584b6fdb4610bef3574c031420c5848e143b75ecb880edd64861a79565c33e1409b1225712617297de5d59918b0241d143da7b8fbd14fd65fe259d59be65cb4d0c087ceccc37af6f66974eb25c2a03fb82a54b9de8e074}
\pessHexLine{b47ff8f6ad8ce7295367dcccf34ba9ae1c67e3d957703ee3c03fb0c880e22ce60a120d89484cc2d2e496c710278a47265dc244c90cc6722e627ccbc53ce38a19bccd98be72945ce800b1ac7294ce63aec15864a318687426115360220696a63262269102e40412a3619c08a696cf34672a9a394c29b67c0a4cc382a7295dc7d2cc205749c6c1b071ca35aece8dcc98611651aad822003a81d6e324e2e8cbb30d}
\pessHexLine{47b08ceb9c451c86df9f9d7592309c615e2296da643832e702ecf2a11491e2860fd932952ceebe3c64b9992b7e308fa7dc401b6e645377c296726e5a68ab198723ca2cdf1ff334616228d3a59019261a2a0bdf25116586822197874aca49d0bc7404cac92c9fdb3c80e676c1d1dc8432b729cdd88737984733e60c33dbdf7a4e7f8e13f389cd8e2b6007ee7effcb839d3dd8ee097fd073073de1f9fde73dd7dd}
\pessHexLine{f2bb5e533d4658e3e012844f421ec90bff055dbbd9649a5380c1781e5d616e50e695353a66e24a77cc3a00294a2cc883f5e6508afc153d771303e82dbc9edb7f4997c1fb57e402bad2ac5018c2ff06bdb23689610b26b0ec9d7027c871a9d0b5ed5ee195701ca4a8543c83bc29c50e1c941c6f70507bbc2c1dbfa0a71ba6122a4168fb015766ec86c3714b796d68844532a19c7c0d7d0ac1edfb2f7aee05c644}
\pessHexLine{c5b8f0bc0aef600ddebd747731fd12f565ef18114be812bb821eb5a029d11d84edde45418c8b9a18c7fe4555ff8ba2fe0754e212eda88556e4b683372aab78ec555e6df507855b7eb342362f8a2a1699debf4f91b28f82a65e285b4cafc6dc3e56f8a8e0bccc35fcb2d020d1233849b42136fc0a6e848f23ae9378ce8f5896a4cb60c8144e0bc315ce1d92f7c0bd45a12840a334bb74c95df70761f894ab21cd}
\pessHexLine{a311c51ae48ae74c21db7004a65c4ccd2c8866526a8edab1e70503ff31251c6e5c9de128e250ebd78a6810ba33e89c6857e4c022149334825b3f6f8f343b6df02d04363b8e533196bceca60323bd2edbc4a1d19c8290a6807d8213f809ec7ddb78e6cbeaee9e6c7cf7db472bdce461a3ffdc6b9a6ccc52eaa61863be4283d5e339473fd0a9aeda1e8e3a5e16e11287ba5ce0f4cd793c4c6ea4a98b725fcfb329}
\pessHexLine{73159ac1983e7d0476f7e9d342fbe8f853f6fa1a1175868d8d8bd7af07efdd0702ab20f40c772df26d07d608defdf1efa04790652828598be15a2d883c871d0b4ab48e88d68705cb569c07f747668238b90971b4689e4e2084d00379552bab5bd2a63d009ff89781c06d1158c5c6330ad052c93c580222203550845677881e1893db1aae480e0fdfff8dbd7b6dafef5db7dfb7771b9bcfbd7a6a26c2286951ca}
\pessHexLine{c616b4e46ef516ad046d545d7f6a171f02aca6cd9bf573a1a65891986b1b3510198aaad7352d055b036c0fe838532bae931c9264d56a21ff90234d051555c051d0073549a94665d7953a27ab0e37033c4d323a029575a4167aac7ee8571d4b057e65a7d4026bb376cbb195221f4e827ead6667be35a5f19c87b6822c5740cfa909cd4286b95c14e62dbe95422378eb0578a6131aae2aac59bac27c3ab821ba05}
\pessHexLine{e3218be35025d3998120a854b45e351fd2b578d3d1415c3dcf303d74f12adbae0df68cd3965e9cc7023ce989263d355ba2dc0610b1dc5ada6b48f7a26628403463628ae637f180514b7885466825d4027e46522c60137746db0e8de05e67400c3c44b5f294428ce4dd2e289c564feb68f1fdbbcabf3caad951cdf8cb2436334b0f2b9dcdd39006f7768f920f6edbc30a65f1b928db544ca709b800adaabbe957}
\pessHexLine{a50686a98f9c22ee8ee3b4924795e1b82af4fd32b6295cd8e92477dd7e5921a7d347424ae574d058b39bc27e84e77edc58e91ef78aee6e4a51d7c8f6a880acf85c3d6b0db3f3c8f9d8b6985f375ac9aab998c8348607cd601631c2bb3fffd90599f129ab9c53c6f2f57ca5a1ef9df95a4d3d68da1a69dea13b8d6ceb5a49f6aead48daedad1a6723b9382a0ec911ead9ef8526a02a98fbc228b80bd3488aa9aa}
\pessHexLine{81272dd843c927130b597e0dac072d440bb175e7b32065f8fda47721d649968314e972d5fc988afbd079a81ecd7653a1e4b45c2af7b2edde69bb8678eac08fdf613177ec9be2bc59f413b515eeffcbe26598c9388c1826359a78b81f0cec522e357e4edf2466e9ad3e570e0b660e2a52aedf9dedf6d0de953100ebd1e39b7aad66bf1a7f2a753dffd104dd673119ad101acea27e64a542406fd08f2f76c4ce52}
\pessHexLine{9bfbcff16835d155e6da3e945f7aada29efa8f149af69a62cbc1a3c5b804dac35f87a2cdc1e77417f2b99e59fbc564771c8e1ee0effffed1f01f504b03041400000008000000210017d567309c0300000108000020000000416e616c797369732f515241434d4d6f64756c61725072656669782e6c65616e95554b6ee34610ddf314951d6972e8884980810c2d12c3832cecc4b116590c14a2d56c4984fba76e}
\pessHexLine{d29232c82e0866b6017283017284ec73149f24d51f4af4fc90595062575557d57bf5612bb4321d7cdfda4e9996125edea8a6e7c4dc1ab66af73f2b739f24e7cfbe803bd6f4b4956b2060dbb5640db452f71dfe760aba0d836ea76049389114753fdd7d7b79031bc21f982d80c826a14a3e30d3390f6d67bdb560c4f606ad05b1f7c031058b1ee83da0474c66dd4ac28f519a96325bc2b3f34412c1ac2694c1ed}
\pessHexLine{d57c5efa504f924e9466126e896626ca21feff18bdde60400bef23954a5225302059720696d1ae5532491ab6026d982686c12b095378fcfdafdf20dd86b70c52826f2f5a09121efff813656f3398ce1200ce3ad8e12becdaa6dbc0368a841795937834eea87d1677bd842dea4954edadd351a50f68955e2345e5aa957744ae19882c1a512408adace66d87301a8bd7ca09a4e2bc722629eacb49b12babdc9416}
\pessHexLine{4b8c3c689ba34d953b55953f3f4b453ec97ea9f2c99759926035956162805c5bcde8ffc78d1123cae92c80ba66721dd10fa8a6b39d4f74eb91628e03bd28c8cac92cc5ec3a72cf0288024f8d513a9c32787cfdf73b37aac7376fbf394310f957d500c671b23ca07b6c5183dd866107c287ccc6746fc803832b04947e8c6e975828c8f2008d6d850625f9015eeeede202cc0e5efaab81afb2cc1ce90e65e11da9}
\pessHexLine{d50b59b36d2d885e0ce12e9db3d1a50f06add0da39f71aeeb9ac078305900e2e0777f3631b047798ecd0045e7f6ac5a0df0e8a6b848d1c07e7b3d09e2ef39ac7d29d18a2aa9738a75318f512ccc0931fa9e9e54af106c11c490eec18b74258adb4a34b09b6764ec73cc6922e22e05de85a77a41b4f473aeaf14f9529360ad6ab76cde25becebb36dc9d5baca9f8ec127dc54f9e7c6ab721f0a603c51d89a7544}
\pessHexLine{7455cc11d36511483cb60125da51373f95dad715c58305c79a40cc7f120a6456dc11a3a4ed4c4f717be3e9df7fa2185f24c74d675aac5e2017bd155c143f90aefc951985a5c5accf44f644221661dbf552bb45fc4ac069ec372e078168244efe1e0e787254c0774af1d1be232eb98651d530c02bfb285e3e15bbb94c53826c2ccb495610a46e894f75e26db4884236710f7d464a61b5442c2e1738f8e5825f13}
\pessHexLine{b69f63524e568c4f87b85cdeb9e3d64bac2c669856d8eccf33d7f1d938e3e3c2f12523d359805b536543a88ba059bea7397ca892a3c108e914f1d603e1bd1f12348ab3160c2e46d3344c18c36f2f3e1ffd56fe07504b030414000000080000002100805dd0d6c40a00008021000020000000416e616c797369732f515241434d4d6f64756c61725265616465722e6c65616ec55a4b6f1bc911becfafa85d20bb}
\pessHexLine{33d6ecaced2039c8a203ad69ad169215c5326c600d65d0e234391dcd839a1ebe841c16411078af4172de1c0224f905b9e7a7e897a4aaba7b382487b41c6713197c4c3faaebf95555d32a1f97550d8785c8165ae9e8572f0f9fbd7821859e54323917836b558c3cd5b9a84c2699a85e4a91c8ea622c06f21eebde9455a23defcb2f3e8143c8ed315049ad9289045124f882725cab1269c0b89253554e74b68061}
\pessHexLine{39c1c95ce86bd06339502253b712ca427a433547127c146e284795c871750552d5a9aca01c027e423d2b61a6ea426a0d5a8a6a904a1dc1175f7a85c8a526eee1fcf9c54507cb5e3996056c8e9f8a4539a9618b2e609bec4ced95b8ca243d9f5b862fd4a890497be4a5d1c991c8158a7faea6657d381810fb6f549194b367623c460bd1b8a149ece3e67218f5d58015582d0c17cfca6250c95af2a9ab43e76291}
\pessHexLine{9522f10a7c2ef3f1a4e6255a320143f75926b4560391795ad6b1b10d1a627e8c5aacafa4a8353c7ec87f6b0b5eca415f8eeb147efa339cf3a6a2524cdd9f692835ecc3a9d235dcfdfecf01f8093e9a6f297d4deebeffeb4c47992c46758a83e5350e5e894c140399bc92b80d69243de45a062dc2b7b84a4bf4069ac56d378eeadb33f9adac4ab8b9f4b2124581a2ac05f3f9e9e0ee77df7d0abda7f00c0c5f09}
\pessHexLine{200be5f5c6c25bb7901495a1ee56d7c3edc68e99dbf10625d0fbbd52075bd79eb9b567a49ffdde4c07cb4d7eb2df43796e36761dba5d49990b55341cdd78e2ea0a83075e50c0ecf78cd1d120e554568be89b022d6d167b891c82be56e36f8a44cec1a7afa8b55f1a2bfabc9f170601d1e1f9281763f0879302e674b6df85191106c135f8f3e8513415d9dede3c7a4c5f8280de27123f47b2ee837f5e8e3142f8}
\pessHexLine{30738cc71c551831e057c8c9b7184370833a10f840f2121f1e005a006266892c18443985da449f49542eacc95b71fc2db503bedd345495ae4d58dc0650116f200c07c3aa2c6af0a7ce85f0a494999aa171980dffe1fe11eafc117ed3598961b0e20f8163ec159e3725a3467a92ef95fc1100d9db1c942097c49db3920bcd256844b400881a90134224e76280bcd5a24225825fecf71ea179c675e579e34a4d05}
\pessHexLine{faa6b57faa4629514646a381d0f5e97374267be09afb067c4c44715497e5316db494d7896672847afa60aaa85c951c2649d5d065f9115eea6724e07b7ccfdabc4f076f390c97d44265865a63a77e34ccc4083f2a51a04bb24ad6b904df08b539be8c0d3347cf967336cbaa93ee14c1a2fc895cb4803e626e895378746f2969c9d7b4a451deda1a661317defdf0f77e84696aefe7a1ef1b975e5f7963fc3e8828}
\pessHexLine{a1608eedb3c59ac7af43dc7ef7c33f96ae85e9b4ac64ce47600ac22047d15a92eed6823f5435ceadc7fdc1e35f1b6bed23d7005f95651621ce81ff95aa5fcb41540ecf446dd4e4cf507b2fc996469439630af47ad0b1b6d37c01b072153b5d994b98df7dff179e219d5e2dac8687f4b47a18cea4628a193237d0d0167b1f6583293363a56178e231a54feba84607d480f223150c1b69b8a1b224c591df02a533}
\pessHexLine{045456009f828ffb5d420dadccc875c7ec06a43642d19f2a6a4c84f2c63ef23992560cca62541d562377605d12c966a1c6e20eeb2dac45deb617c47c72882f42e058dee0409ca1dd5043f360731ca5bf04a26bc95a286389584928b399a30305bc6d0c180e43678b4b9868cc31a81fd61b9b70b1a239351cee565daf736e615ce9ee0f7f82796fb1a2b74a0e15f2860145892fed3d75ccc4aaf88d752e9f0051}
\pessHexLine{ce6bf8451c84b8152aa3ed6a983da1370aa3a536c57f419d34be089c3eba4d98f299578bd8f81ce603128e07fff54fd0932b2ca7164f8c815bea6e94ed56b262d3cf492b794d1a8e7043ba2250a7b5c2d4f1977eee79a2ae2b7535411c796baa195561d53019284cc297bb3320117ca312ac2839133ba8f7bc32474c59d678e8e31b6085c6533afd00b4f65fe30ce77774873f5a8d421ba31a9c1e740130c2aa}
\pessHexLine{0361b3f47c37a49b45130319bb815a928fbe6ef64c69cfb9c9b33c35e129dfefb7c65e531ec43e6b92d55c7a9deaab3e3c849e359fef4fa0c9cfed059f7d069fe09cad08d6661002cf39b9ae8e5b9a803b6901a7dd0f41e7256099f0e9a3ee903d87bdc7344dc68f0725fa0ec187317d344612c642862d77f887e57ca3bd4ed65a4c9ca27b4cb791e8b5b4b9669d784c48324781e286d6b1a1d5c965af51fe4e}
\pessHexLine{42d50cde1e9f86c7c78caec7de2ac4f443da16ba6a219c86e7e1247415085333e9de45eab1e7b9c8c945751d1b317d8e54c9cddabbef40dcbd7b37d37b58d386e280e229a586eb067bb7cdaa9e757affe06b15fb8d9f2b8e8d6a99f8a992178cd81f1a8fabb1c1ad4cdc7bbae9a02a784fd8acf61922cbca195544dcbe747010988c2f28d75d50d65a7574057d5b7a689ae9e82aecf4055726ed8ec24e9cd004}
\pessHexLine{c3c4decd03619a2f3bb515cf68cb760dd8dd1c743b71c96b21d8f112a3ee017d5b418c26b0abe19423289456f7a2f57151795553eb8b89390ecfb0bc0835be61a6654d886224db8c1aff5dd995cec278eddfb81c1f11a1b128e833b6d428ffc4334e401bcdd84304214cceb70843182c10072eb867e4e40f0f9ca2978b30d717d2d684e9cc2d67d8c01d0a0eb847dce2f3542ab92dd78c0c991ad6314aae5be2}
\pessHexLine{a6e4f4ab3aa265af4586226a45816745738fba53c57c8cb91fa2e0379df0127d9b3e58b77b5ed34d5f182914ba1f164040b6b19da0159d4c16f03b587da3cadc9929d5d8c69dd597fac14defc4440cc39d13858ba20965833c07ebf354b40c52b6fe96ccd6730d80d3748098f637745f74b8aee2d0573fd1c103271f2f66104078e636bc6b4f8bf3e586f6a8eb1328223bb36cc3e5c5419b584020ef0cb26a5f}
\pessHexLine{026a2419a218f46198a36f945df0d31abcb5d968da5e26ecef12e8c4645e4bd11ad06faace18edd5f87d8a0c30b56e7d5258b38390f331ab1de49c570636c1a553ce6e56127712b769b6bedb86fa0c45ce21ee5f18fd1865d17f5c14e182a155c43084c6d0b693a59ea0ae26164142a72444078a8565f58fc3af9ca92f0e4ebc65692ff371bd30970a381f9bc7359007d1a2c00259a56ecb7820f896965b3e22}
\pessHexLine{d8b47668cd8650d8994643de70d9e2f09a983ec1fa2217730735033136e990f13793d41815651d8fea16a781732e9cc7bd718533354451b0ec18e91adc80dbae1ea401bdfbdcc699dc75426c4f4c3cd8285b9e9aeebcf763ca31fdded13aef84c9b648e49ce956af381d7adf36979a2d5b6dfe28c037a4cf598ef5837afe76d306e62678f58a841d35cdf9c064796b808346c53cc1d15c85697eb936e162b423}
\pessHexLine{847a312374bcbe83fd5ad225d4764edd25cbfa358b83106a16c8f3996cf4c8f5fcc8a59c338bb4a27d13d2f65e9adbe6c2f34b7baab967fa9873794745818bce6e773ceeb80d03df264824c1d70e41d050b6ea7508d4636556d623572e795af25980198a4ccbd0ddccb51f097762512461e5b461aa7a728f980477cfa6eae5a1cb96acee2671dd747383dda61cbbdce4719bcedd714395d5b25a39ae0142be5b}
\pessHexLine{5bb9fc8383274fad710b5cbfda008db1fea4c6e87d2dd07d5b1c935e54f3b3972a5ce5c7f512621c361feeb254addd8efeef3a9d1e5b79bd1fff989ec0b040bf1b7531f1910dc38fd00bc4ff9736e088837c4b99fdde9f9b0ce677fde4c4fd1cecf483659d4eafb5c2dc2089c93bf729bb761de4ade787f4fd453be3d5d1b65a2eeef6e15d555cbc7c0b1c0f044947e1b2ac3231e013e865d86a8c2bb0d11a5c}
\pessHexLine{ba2dc6faa92b33108049b2c0f36491d06beb7f2ef837504b030414000000080000002100e4c2e1d6300700006012000026000000416e616c797369732f515241434d4d6f64756c61725265616465724c61796f75742e6c65616e9558dd6ee3c615bee7539c5c1425d734bdebb6374ed4c0f17a910536aa6b1b0850c32046e49138599223cf503f1472d75e340f50f4323701da3e41efdb37f193e49c198e2c4a}
\pessHexLine{74bcb16c899a39bfdf9cbfb1ace64a37705e8bb235d2247fbe3ebff8e61a33b544dd067268f742d599c6066fc5a4c45f26b9126da9441e0427c79fc16d813095da34c7732d2b8486f9414da14261161a73a854be288506dde9076900d7226bca169a0203e613b4bce5a445308560de95d239318a1c7502ef1b038684d439938b3cd7680c4b9bca35d18a26d8a056097ca59aa29366b069643d3320eadc73a081}
\pessHexLine{02354221964886cc4b99c90626b266a94b512ed024707c12d4a242331719c2d5e5cd8d83e01be7cbb5b5e88368d5a209d41c6b38c4108630836b34325fe03b514972ff4a2e55739e65649513c39aaeb452d3e4adcc1aa9ac4ddfca3a57ab0b319f636e39829aa4aa6abef04e5ad2809c4dd59c1fa112ebaf51e8668282407bf387d7fcb34740f1f016e704d5ef683b0896424b2b2e5c195006cee083340d3cfe}
\pessHexLine{ed1f1184397d754f053fe68f3ffcb4324989f5ac2968517da4c58928459d617e8bc44632f2119989512026138d4bb880b31178389ebc4b2af111c1a9cc81a4ab8f9ec3209d2a311df89fdcf86365353b963f7833efc6f8178a0578b8f7c272550959b3b85e3224e7dba0f0363c40785389b2bcc90aa4d3c66465d5909bbf27105f0dee6d4d2e15e14d4ac28bbe4f51528a0996e6d5e146a6b47627688220c729}
\pessHexLine{f0d1960412841bf2c7a2e00c381b10bb85e26c14003cfef8ef4d7c1a4f5a7a062021f0d533b0538ea0bec944c9e077274958329b4d8cb90d81d75f58feb168925c2e535e0cf94b562865302d316d568a9657bb42a21e0df31484104bb6694f4ef8a4e08a61920a2b32f3344aaab9660f262d182a400216863cb3ca49032be30f2d6705c920a21c3399a3b5f2b4d369e4c66ab4a2e8338a2d37eb614b1f7ffc0f}
\pessHexLine{fd3a94b91a4028389a5d686ccf9f81eec2e2107087f3d02952a9a21ad250248522398dc991d7f121dd2d59453644ce082dea8f365c2e1f16724986aa9cc09969bfa0715a42f88eac0b292d13b3a88e94fd884e1e8ede449183359cca9aaa464e74968d03c5f23c1fb0f0ff7f8225798a3e4a3032536dcf71380ba2081e7ff82ba4519434643d17df9eee20501595d3a704045907146b4ad32993efd206fab3c0}
\pessHexLine{6fe376ccb0b874ea17074f202d6e16c0a7cc15514215dcd2c893f148246ff83b3cfefd5f10cadf8ca381f4bb1d8536147acb5b51acc46693ac1b72670c32d84b90f196a4db2886f37f450c9628e7e0065553fdbf1bc7d6c5f84a68ea360d6ad3d589dd959d0211f78eebdeca73a02e65c33630326a3ab526ec470545a587c71a4a7a2871cf98de7931cc21cd87c6b3689c13831c11cbd1f89587d702003b6ec9}
\pessHexLine{98cf2576316cc324a5ea5db6f15e9877ab7b6add6a4a92ef3f073d657bf50aee48b7cd663aadb45a942917a412a70da4f42210625fa5f02155d3b46c9c83310f052931f5986928490d96532bc1eef04a9f93e1a504943572552243e22f532e1f005921ea19cf2ad3a1808211bc86a38110b87d451c9d37acb267195b4595bfba779581279f6b0eee704d88f77bd6fb9a5abf131ef9cddeecb14bb16d0c57a409}
\pessHexLine{f3b7581ba490a2c219aeddf91d1dad93537e8862574ef6291991b4cbf794fbec0b2539b2cf361eee58079df71c75d3c6acc77fb98f225b8b7d6df00ea7b2fe8e9c7ab7a86d98932bdf71c02f7930f19878d77bb9b98696063b1fa997bc9b71909deb59dfa55cce24959570dbb28eb6458faa5bb865a278b4e15d60f474e60382d243c406b08d4616dc4fe56f3d7febf969c0854bef9ef761f352707caae3c327}
\pessHexLine{4f0abc1d9bad1ffb4b3b05d0f56d5704787ceca47346639dc79bdd60d8ec0643d7eb0fad4d9f31a34b234714bb8f7b0f912d20c03525c13517affffdb79b3d6e1693a69d232f6f83b4677043e3a82d0abf855ee8ee6fb63b9bdefaa770db52c3ce987c19fd2a4b7292feac253b9b9f600953ef5932d4a64f8e8fe17ca6112baca98dd480f6be56e28c0eb994542879851a76416fc48deb8c8653ba5c952521df}
\pessHexLine{502f77f79145e56e503eb5dd05ee609c0d97db5bc54bd34066a7d8e149e0bdcdf4c45e3317668cb0b13b035591edb8b4e0679ce6dd94dd6ffc1bb6ebe8c1f7b633b6cfcaa3ec78664e809127e86762e7f6cebd224bec55d9dd0f49d392a78c8ae6ae174a5bd675f674c8d5453d55a5bb253be786ac0860b73f6731bbd27563d35655d7725d3bf6c8dcfb7982b5b29843079c6fd9ee884293ea3e7ef4f653c4c3}
\pessHexLine{44372ff0d3693789f8569ad0059c14606df3bd43814612bfd1778aaee51eaa610059b2e05bdd250f38b0924d414bdf035f4961f4c76eacf81e8caa10d62d2dd93354138e62ee96c53a2eda98fbbdf73e356a4196a4bdd7656fee83b0423d638151976ba3815abb3b2fdd5986d86abbdf96d0ee98fe64efea1680940d8d1d3a54ed1ae459c54e3f457c084d9f223caff3c40552b186a28de24e300167e53ac50c}
\pessHexLine{4940559aff5ef897c7cf504b030414000000080000002100f34e8b043d0700004d13000025000000416e616c797369732f515241434d4d6f64756c617252656164657253706163652e6c65616e9d58cd6e1bc911bef3292a27cf48f4d852928b6c6e20d9de7811afa0580604d8f00e9a334d72e0f9e3749334b5091020c1c27b4b0e39ef254092635e240fa127c957d53d24871e49eb48b6349caeae9fafaabe}
\pessHexLine{ea5656d45563e9b454f9da6426fafdebd367df7e5ba58b5c35afb54a75f34aadab851d647d82cfaa3269b4d54ef2aa6ad256eee2c5e565f4468d73cd6f2fb56a92d960f0e8e12fe8344d1b6d0c35aa9c6a43d584ec4c53a19559343aa5c2d926235b282b65592576a172323305994123e61e189a646566f5c3154c502e7e0eb123c91769564ea956690a8d5e93b1ca6a13d1c347835215dad42ad1cecdcf63be}
\pessHexLine{e4c54155eb926e03843a0048a4dd57176a9d572a755a2eb265654f9384037fad4d962ef4d7aac8f2355d65655aad9ea9bad6a948894f174d554da2e75962b3aa54cd9a1c822f3eea64c1af0625ac5445bdb062d868111c186de3aae6472ad4c797d863c75a594347bf7ecc5f7b02af75f25cd77646bfc4f260a99a4cb47dbf425a0c9dd0abcc58baf9cbdfff48dfa7f8284fc18c1fd39b1fffb13251aecba99d}
\pessHexLine{8514541ff072ac7255263a7da3b10d3ad211bcd4e15671700d29a391135e0d076a3c6ef492123a19d1337256538281ea43bbf696d738d21c907645e8ba15ba62212e82ab2c4534410287ccc9a832a19384836ff75ed1754891fe88ba1a64254a037ec3b773fd56371505573dd23071f3d3bf827365a36b08c539902c756451c78602b61eaffe0ff3f49876746a8ac3303a0aa3523fb8f9e9df3bd0cd5d02427a}
\pessHexLine{e79d9cbf6fc33f65dfd2aa50689616a179bb78ce8b41806499457158c9aff0d1fcf028a4030a7e85a238b82c549e5f26338d22d7d14a927390544de3aa0ab50985559b6d0afae4c34d36c7ca68b669f20a85d74dea20d5130252ba4134a7400d98ac4cb80527484f46694873baf9f1cff435e209f0c3ae6b1d250a3d1eec4719725e064401b2f061e7759b161004fa71da50305e930137d13ba76228bd8a06a8}
\pessHexLine{96ba59479e94b4194a70fee370d7785c3755fa1e710eaa22b33b6900e30cc05155a30b1241cdb9bac7efd1f95dd103bef11a617db9c7e73d3e0f3a258ea22d6abbeef1696376a6969a6aa180c74ffbb2ed2469514eaa3ca57d890d03361978362a16b9cdea3c4b32bb7ec26a339b2df10c43ae03d056f8f778c86d60164912b3e918e53f94d730b4ddb4fbd69bef54ea93ae2cf7d0a06eb225b89fda24496572}
\pessHexLine{af9db862edb62698edf30e8e94c3f732bb96e26657731d23b4b89ab0bf71934d6796e29eee8fde609d67df433acd73526de2fc50c30cc03c63f418523fb37edb709631b374cd53ceca1034185b427332c4da68648ea201803eb89759e2d39f48dd7cfab43287e8f7a17aca9905d8e427e17364a5343c027a4a00d1d3f1779ff31fb4fe93eeaad9a7b7ed12cb3d38f76f684b1074efe6c23e9c7eedaca5fcb345}
\pessHexLine{3a15d9bb28deedd1409f77b54c76b8e1b4b6e6f3ac0080c96eb601c859b7dccf76ec3ea1aad053d5eec7a1a2bcb5aa8ebf3b8b8caf9f605383fbc5e2890b9eb48f526b36e6adb1d1f984ce42b81d6e6c7a955d7af011c4e36a51a6db04df42de770c8250f21738b68bb8335125bed8b094cca4fcee613bee29a08fa173d0830d292b516c99073d7142b24170f389f340d855858e5b0916ed9604338a670eb4ec}
\pessHexLine{c2c6fde9dad429e5fc6c80d31f21e9edb8cc88b9db8ab24dffd5f6a4f1845261e8aa84ee77d0333c1b26eff76ac2ae3221dee383fb41baad251295279287d835e84120a01cb42515b6f06c03c6af89a56346c6ef1ca1b183dd603de153b3a2770c286a86096c2b120efd6bc4d4e044bde342dc5a640958e45f8e0279d2a63ac9527825106fd2ca5bbad3099107fffd0f08641f8b4d7173454ac3ec1cb0922f3d}
\pessHexLine{4f1de3fb082a1b8df380e679b3c784ae4d0cc4f2b67e246dc3dfc4c37b5a15e740e7258f1a122c6f7ef8ab3f076c6a61c3d67936b131081d81cff89830079817558ddb851cca0501b4e3124b6f71ebe0660bb8487b86b56463192d557e383f50d1113fdd4daa02a9842a83c2efe1e6dc3f1efaca900d2ff903cb66e6d53ee12d853147ce0d40d1be9f7168075b031dfd92cfbe6a9db7ce6d68d057672b8c8b40}
\pessHexLine{014c5da2f9659a2dfd76478d7b81b84aea9b175f784768c39a20ae3dc8a51d7ed688706ecf26dbc2097ac9dd2f6b07d25d0de6b879d76e879dc47078cf9115f7daa98efd9970d9de326e29ba40a4b1d4c1f9e9720b475b98770d7059fd461623b9ef2fccb9c6758e57ba63ccddf477e757124db2c65877e1468296a4e49ab92972100c624c7cdee33e2b1ead3e533cd2141fce5e20c89d5bbb2c7f6edd39167c}
\pessHexLine{f96589e42be8ba60195ceb95ce39345c05f1e3d8579a1226e3a7552687963f90843efa8a9a492e9f0d720ea61d7d2516b6fd1bb0ffb191d340dcf97e21fc28e27e984f1679fe3bbdf67ed4a39b1ffe1674328c79fd5236706f026f08bfdfbe74461f00bf52d95d3d3b3a7cbb4847c4484e0cd03bfbddb9655f451f93708f6044718ff0000bb67f3ef9a6b47aaa9b087d85e4e8f4725170574551f8f3a4c41bcf}
\pessHexLine{dfba4cf9ffdd7f30fa1f504b030414000000080000002100dd3773311f0500007512000025000000416e616c797369732f515241434d4d6f64756c6172526561646572576f7264732e6c65616ed5584b93db4410beeb57740ea424a2387eef031b6ad90d15aa1213d65be1900aaeb134b606cb1aedccc86609dca82d8e1414e71c81bfe55f42cf48f6cab6a4dd648ba2c8459e7e7cfd989eeedeb079cc858293}
\pessHexLine{88845792c9dad7e727a72f4e79e409aae82b12329f28fa0d17be653d79fc004e7c5f50298108a6823955cc0312f930e62a0041bfa39e623c0245a59230e102e6dc4f42825f4a6422a88f421e5f507155b32e020ad384081f7c263dfc4a8889efa30c498d50e9421211a5088bc838a410b209c26a7b0a75274c4805732267d632a011484a8417b0686a0c6b0989b65078c95484703578fcc48ac89cca9878145e}
\pessHexLine{3e1d0ed3685fa43e9e53e253a14395168f11f0421bd5e797824f0599c3904d23eae72896a46ac46313f39c7cff0c3d50634ad0c946a7aeffed089c53ef8cc698aa16b22dcba71308d02abc5d4204c7b0faf98f9fc026f8eb0b1641e4802d438e605209e653b8c4e449e62718584c30c95c9130d572f0b3765243d9d1a3460b897d0ba026158dc1aee56eccae615e3077f6e74cbda25e8d4f0644a1a2b1e6380e}
\pessHexLine{f47e2c53f4d942bb62f310af091ae8e2049d0ac09e1df7f154077b7c053ef550c8a94612748ef78a195f8335b7c09aef0556128fc95bb5e63c09158bc3abbcedb603cd2ddb3bccd67d1dbb7c7f9fba0e344a7d4266e7be3e65b555ad8a2f336ff7d0818352a790d9bdf70d62a157eb85ba1be58bb0eec051a94f9a7b785fa7ccc3bb8b57d923d92e6c7d6c348a7df0794461943686580978bbe90a694bd8bc6b}
\pessHexLine{48f1da7918a3a588985275abe2e1be22e7cfd834b855b351df535de829a107c3edca5bcfcab2b04973ec03a6098e3c2e7038a88a66080a7be002863000b66e7c76b29680d5f56f905e152c1d4c27801d686e02a4bf73850c1503893cd96b7ebbd4070dc8d687011e06e690c10c91305c739778a8f7f0e7b1e18698ef998e71f1c8664fa4f3f1e5862c34d9362d9e40ce7da746316990a4e8e226834e0d6fefb9}
\pessHexLine{1c9f41bd9f66096cd61b38b0fae54f44c39ad88dc4b6d947685319118307289896c1aeecccc0d8331d88c9169aceeebdc8f0b03773cce58daf1098454a708410f85bb2790c3cc20ef55ab83a3c173d7353a36e86e86e8272b3d1648276bf8ad3af1ea3279b37b31659734d2432e2de483f223b3aeeeb0ac0e75377dc427aa384de74cab15a253aed127aa702ab5ba27350423facc03a2a8bb134f8461e2deb35}
\pessHexLine{0539dbe3344a39cd4ac456a95ebb94d3a944ec96ea1d94720e2b118fcaa3ae48487526b179bb80c91ffd400577f155e11ae3271e7d7ee1aeae7f4f7f9f7da9a81b2429cccdca98bec2112e5080cd2690ee1e0b77e58cb5bafe35ff7447b810ecd17014a726c69c8794441a6814ca31044b3713c43562fd5371ad63348ddb686b442f91300a151a2da00d52f47dc6d09dbd4196a01386d36af5ee2fdcb2160cdf}
\pessHexLine{eceef7b3d1eadddf9bce31614a6b2de1f51e24b2de58d9f862e129c7e6b33504f80cf0af10827ee2800ae9d4acbd9ba9306371e916dcfd802518f1aa873bbd4cd00333dd8d5bf7d982531fea953292867a2ee66cb4aa96c1d6fef6aa5dc524b69c3bd9d1d226d56de75fda8af396d2fbec6ca1e1a95d6aaab3eb47e1fac493c22da89bdb463ac5cb88aec1e265e466f2dfb924d3095fb2a3640b846ddb9bba2f}
\pessHexLine{c03505992d0c8e8e2b37aba19f8d7c1b6d18f13cf3e1437880f4607bbe6b3252f96c9b96018151313ef4fb50f836362b416e0d5807e0a27f1f32efffc351ffbf199c77993bfbc340f76a8f482aa1a8447a9f7c7ac3dd2d14641ac31b81aab23050ba222c8b467ef57faffc03504b030414000000080000002100afab9deea4070000d715000021000000416e616c797369732f515241434d4d6f64756c617252}
\pessHexLine{6561646f75742e6c65616ebd58dd6edbc815bed7539c5d6051b2e6726303ed85b24c91dade75612775e3a00136308891389206a638f470a81fa3178ba217e903f47a6f7ad13e41effb287e927e67f8234aa2e2ba28364e1c71e6cc99f3fb9d8f52f35c1b4baf3391ae0b55847f78f7faf4cd1b9d94a930efa448a4190cbef9fa0b3a93639d48b2334946647794cf203e1669ba26236d69329990b024682e4551}
\pessHexLine{1a7e4a12238b22a4f73853e078960c96ca665823b91aa765a1744665210ba7b510734993544c49540b633d9346661657894286f4f537830c32452ec692aecf6f6ef66cd5a51de85c66b4efc4955863b767e3c6a9db5fffa04d52f4ac772e38d5d918becbf76294caeda56bb14eb548e8464d1118d6756df4d4883939e1ce42a58fddc1829e84676a6c111761d6f44165895e9e8a3c97c9b55a683bc8a05ecff3}
\pessHexLine{d2ba1b115316ad349ca6a270091914d2c63ae71d9a8bd58514c68ea4b005fdfa572ff067305808a39c026f59902e684857aab0f4f897bff9e42578ac3ecdf863f2f8d7bf2f8b3095d9d4ceb0a8efb03812a9c8c632792f710c3a92088649bfa3f80152854411f02e8edd375a3fbe953f48a3e9fe76906a584b99b6c2d9fae5f8f1cf3f7e49d12b3aa5caae846082bedb137c6804391629a2bd2d4f0f7b2796cd}
\pessHexLine{890ff0a01846baf00fcabe6e64133d172a6b75dfef495eb792ae37cc9e1983444e28515385e07b59138261552aef706821cd3afc5d8684d66787d180082ed10262db1bf4f8d33f32fa8aae758e6a7416b8ade0adb0e15c27716a29266fb4a65c17caaa85b26bfff1a77fd60a7356b15fb66191a7aab9640159dc82bf79781c786e2bae52df48f8e13174064ee4e490c80944f8e601da581b39af63103be0f056}
\pessHexLine{9f8b0087a78e58a5ce5ba257def1c1ea79e5870b91462b7667b4ae9d5bf3d3ae20f6666221e9122a15dff04614cde63a5a85c7ace8e868159ef087561fd17826b22920060026933399017c9a24b6ad70a43b4dd1957428e9ed6af7fd2876ba0b35cf05e90cb0f991bbae561273936749c0e772838636761df0d9e6e11640a9b2698f51f1811b1bf72770df43bed6cecb27eb879f1ed0a1788cf58417d7a12aae}
\pessHexLine{2c97d2b09ba8685d552bd1772a0be5ca56675993bcdf3e0a29f8079701718913fdf6e5ab7ae9a61cd9752e791562fffe57137d6f37658d0b5fc5410c5bfcd08a3beefc3a82757ccd923e4e82cbc0c59625509c13fb0bea06f6f699172538f7f98b58a2f7228700ed44f40c72f103c609dda36a8a3b85a6a4df5750ed1d6e09c80a083230f91b84386b1b7a6b3e5505b88344744f86f8befaecf77c1603c39ef6}
\pessHexLine{097704172c78e6748692ebc79b9419c5d1abdf2afb47390ef5043927865738b7e93d3848c26fca504dc85b400bd840995a3f9c4a7b558ccee8058ff98c0a8dc1ef6d37fd823caeaa314cbc3aa7ef439e290cb77ec8b7f848bec6c53ec9b490c4c3673010d61a352a310d3e5640ad0c625e8e1550ee761bf93613be8e163e7d5009206c861db242a51c980d7ec11195c4793dd43da757ba49f9e947128f9f3e2d}
\pessHexLine{8b23204220bee5c476b2ec4aa593bda7c0cf9b018c877d69356c595f5a45e402b84269b8db386d8ad3d69f9056a6743213a333dba7d725efa99cabdac13a379b3229fd6ebe28a29e7ae905f6168655664113149575255ef28eb3eae8fe97a202bb7acb4dc722d56df934c4a146404cec2b61d0ea43baace84c51ce19c0f15f07f6476b40296e155fd0cc2db8c31755abe0782ce7b95defc6088c77d69d1acf4b}
\pessHexLine{1d972ed3e68b16535000b76ee52555d62415216c9c99b23dd584d7d98ec39c64c8e99165e2021c8b83b713658302bf80642e82cec88e1155296f9d9a2d8378ef07b1fa0eaae25a0f272f5eba9e61de46ccc908202ec6167ddd992292e27614390ec22d8640a33921eabd18a2cfe9d84712bdb12b98f76d64bdad4ca1a2def2d2305a72a33434ce4b86111866dd6aeab3c54a669212070315bbdf1c3caa42041c}
\pessHexLine{51e5a8f9ee37557eefccc54cd682b3e5c6396bce99e696fc29eaa9777e1fdacf575bf5e053a8ea4aad87d44fcd6b33c5449e8627ed1d96ebd0d6d7540f3d375d36eafa153245e44a9b82e3b9895da6c8c77c4e7557ddfaed7d177ba471073adb44ee1581579907de3b8c8e31c210948321a0cb0a469a466d8c4e658c3798d8a8e9cc5218424b5987b90944cb2cbc8bf0a40752e8373118eba06aad438e3883e3}
\pessHexLine{2297e3dbc6f173d72b4e64cfde87a6f1076dd3c791f7acbef7c3b9c877cdf5b9edcf6b5bcf030682975cb19b31d4100910ac2787d08c8be41e70b7cbf7fa06d4ff4845dce196dd1ce21c40c88a27d2cee41369aa974c8b9e113bbf51d9a5ff2639c0850e69f93929d4e767f1ff75123f93b1a9cd3b027fed323cc0d222af3f6d887a950b86ce1be620f5fbc05c983b00ff1497f7b85397ed6c531e8d15684b4c}
\pessHexLine{2057d24ff0bfe849c6b119ebfcc655bf702d82b3a00c0e243ca8bf9071ea9af7b1adb5dcc8895add6edadefb39986df5e6e85e37902540028e4a4c9e3d22b997175a2acbdce44f4e0f7f51c168c2cf1563c4ca86e738e28932ac30209ca8d44ac36f722c1babc92444186715986ef2c547b6c9f1e18c03f77027eee9d2a5fd3c76c311fdd7b411db306763dba476e7593cc5773373fbe778b788ea005525efa2}
\pessHexLine{13282b636b4a193415cc1f82da7697cfd87910d430b8f79eecf578d5a123cc4682ce7728b703d426ff3bfc35e87f00504b0304140000000800000021008ef720ce1d0700000012000024000000416e616c797369732f515241434d4d6f64756c61725265636f7264526174652e6c65616e8d58db6e1b47127de757540204988b3216474a62c970004a8961c04aa01517a291401a34679a6443c3ee514f53341d}
\pessHexLine{04582cf6251f90c77ddb2ff3976c5577cf851739b14d69385d7da6ead4a9ea1a8b65a5b4819164e5a61675f28f9bd1e54f3fa96255327dbd60359f28fd301087ac2e95cc3537fc86e74a17d66ef0e2eb2fe09f0b0e789f09c90b7862a52898c1abb53092d7352eb1826b406c3068b974cf82da28cde61cf8874a492e4d32209c4a8b2507260b6b9bab6555f225ae32bd81c7953202af013f085888d98c6bfa5e}
\pessHexLine{316d6a5033bbc7b069c913f8fac540b225af2b9673b8fe713cde8ad48570837e0e54c5256caf91bf576ca35606b6026ff981c3ac7550ed0eb629152bb6ecc79ce97c41cf8637420ac347535e0a26af55b9916a295869fdbdd64acd921f446e849218fe402226f2b1b20142cdedc2a0e62653155dc2927d788bd866ca19d2f1f29b63fcb3b38e71ffc02bb380135c1d0c0a3e835a7ce46f588ed98040c2397cfa}
\pessHexLine{cf9f219cbf1e0094dcc01a2f9ff13e998044ab537c4ab4861882b348c6691805a75120e36188ffe8eeb7cee09e568667711aad63896beee1b3fd07c3cba8e7928c82f4fee4384eefcf5ad4c100f3ac345f42d551760e176a250bd49dc744a4e9c647714bdf9e9816445d3625435c59b0270eef7a3b9f8d93b0c82653b3af6048f104c3f8240a6ed11b7430ba0dc3066fdcc3ebc5b185601979172361b70d61b7}
\pessHexLine{2eb4d8d3f5aea3eb5d7c4b7401160a42f5505e46633439feeee4bbd3e1cbf434fe6698b6388341132dfcb6c6d2a8d1ab2b511b22f977082ef1eb0daf45b142ff96a2dc24d74c63b56059d560ed43083ea2d16532e6c60839a71b8f4d927efd99ffc2b582c7bb41a972245f2ac3acc4be5c7cfaf7bfbe84d7df234a527239378b3d135e96db16b17ad6b6d8837b313c1e60c64dcf0910b25544db8702cd0ab1aa}
\pessHexLine{6d0cc5ebfe768ce4616defaf3ffdf1bf67731ea09f36ad0041bdc06ec891be7348ef83038e878894468f083d652593d872ce3b9771ad35a4a23877a0a89bc3dd25d1b63bd570091f21b1693f27def1c77fe941763b0234c5438edab52878b4bfef836038b4572f4e8fc3ad4a987cb69e2d94b71c91651b43922f94aa39049491c6e4824cd2fb8edc915f18d3c228beb0bab565b1a04c0cd179bbf43333b82563}
\pessHexLine{4591957c666008015ab735342dd5bcf5b3a167220ab3b0f44c997cb8428b8e9e66a33b3dcee16332c4bf7814d9b48c1c03588ecb8a8192e5067e75ea381addc1aa4679a3186c8ebb9dfeaad2d8d4b5d9b44f104f887f2d9e9419e5391e6f4945d797ac0292bee7c76b6bf86d8417d1856ba7004d285d5377bb5d4782806829c4137292d5bc9c41928490b5a460d4f51e2bfe80b19c6439a6afdea645af9b58ef}
\pessHexLine{801907d220ae89d131f628570c09b52bf4da4ac4fa4237d09964596997329399b5ca2ab5b6fe8589d14cd6f0b0eefbf8465099d055cf1384758d6d729f46560258e7b92525035c84c0aea217d4f63c6d4eb9e4b17f90756ab92a8920f70bb593514ec23da889039a44635f0030cf959ceb57be8f06bb1abc8051d87f0e256195e79035d8aff1e390342aa60919c71917711a5d2aaddda9eca561479d95eda8ad}
\pessHexLine{ae622a02eaf8b6d65cb7768cd81af5a86f9b2ae9a2c5d6b201b5e473d6ef2d0ece4341600be0736ca5b699ad61644b71a6d5728b092de60b2afd8b67a8087d47cc174ce2ec86074e40b2a718da0843eb5366ed642950e602070e57766f8f16f55d431d56b9a32ed8514b98e0521aa7544274044e621ba167df3f3ba86de7bad8dd8a03a116bc4e1ef8a66d5e2d5cf6ca51d8bac070f6b2f2b757359a38f51c12}
\pessHexLine{a95bd9cf4ca3435b07de36ebb5393251332c9bdaf39bd95c16d48f3c2fe33bef58db036b57977ffb84c067f62739e26b5f5633a1e910fbacb44e68a0b149ed4e37cb1d0e60566769e845dfe1e230aab081ed03370dc1a5ba2f9d86f1388b77b28f9a7a460f7d657998cc56934d0ccd538d87d14e853573d5a49babbca85cfd1d14ab75f0c87276e422f4eaa523eebded92a93f6f87c3a81b0bdcc99b1e77b944}
\pessHexLine{1df1fdde7d63fb72e257bb81c9efc2b7227f66da67e16b4999e03da256630bb649934a2f33b95a86f61b2a4c18f124cca67d74b5c6d913de937aff623a006055856123bc2bfd8cda099f890f99a6779566060a7bb6d62772a6718a74debcd0e1bd6d1f3bbd2ca8e8b7f9da1e927ca9dbec67a8b62c67359d5e76b6b238d5aa5ed8bbafa0495b7b0ad1694a7378306ea0832653cdab04e5de0e55be03bfdf2d95}
\pessHexLine{2bbad1ab710c0c5fc0249ffb1a0ef6dd739df5606b86a6c09ae90f76e377d6ad5bfede6e5e31a863b2f3d19c45ef1dabbbbda465a70b88d9b7126265d4b2d292e2e2774a4c86dda669bbe96277d3594ff12d831e213d584fce83238779841a39baa26ada9904e84cd9ed647eba75e90c0f8be3f06947487f0ffc2f25123c534161d82f22d899339c189bd3f4a0a0acab54a83b35bc3f78ace44c95cd1beeab7e}
\pessHexLine{0dd89184e36b2d7e3efbdf1dff07504b0304140000000800000021004ae8e27e350800007c1900002a000000416e616c797369732f515241434d4d6f64756c61725265636f76657279456e76656c6f70652e6c65616ead596d6fdbc811fece5f313da00029e6684bf6e502e77c855fe2f87097c0b5121b68d1086b72252d4ceed25cd2b25c14b81eee43fa03fab1b82f05dafe827eef4fd12fe9ccf25d946419}
\pessHexLine{b82492f832333b33fbcc33bb1b11c52a49e148b270ae85f67e7f7974f2ee9d0ab2902517537ce4b370c8d32cb6c426492692370fdccf52a1e46ac94b266f9f10298cbd614938b7ac9d2f7f0347e0ab2852126215cea58a040b61ccfc542530c60f0b4388a74c730d6a0c11673a4b7800516e076622955c6b2be1bebae7c9dc836395c940c35485010819f098e3974cc339e9a7535edb48b81641c681c9005276}
\pessHexLine{1372d09c071e7cb9634916711d339fc3c59be1b0e5fa6531d21b79cf4315730b3f12ce8414293fbae1a160f2a28ea4adc9029efcc0e62a4b8ddd8b44a9b1772a7cca174be6965412931167a537e685a5793a52315d42c41ece394bd21bce520dfdaf76e98f65057c0c41c2661a6c0907b0f8f9ef0e1c1cc23ebeec353d18a2ae3fbd6429f7ae41ba7da3980aff96a74baab935d9b38dfa7b968a7b4ed3ab3d7e}
\pessHexLine{8fd93449460d77cf71cdb7634cdd88653badbc7c9402a734aa20e2a17cd352d7d56b95dc7a1ab1c0261ca419c3577c3c6e0fb216d01ea247cd98c479c4685f2ee5020572fb53c2a9742d007bbf5744eef61db7cc8c74d71682978a889fe570dd24e6f330d4b913f835309124380f14c85d23143b0f4f1e2c7efe87d3b3efccef27dbeef7cdd5cefeae6359886295f0a851311a4d984c22ac730b8bcfffaa9e98}
\pessHexLine{6941e337730c31e4295cd1dd3d4b04e16c744362f866caee397cdfb0b4163a648b64466afc5be813caecbebbd7b3af306b3d7bd0bb423c14f64e1bf6f2d4b6940d44bf472416e2d70d717b9c499087df1236da5a57ee5ea9f07685c266d04d308606eac8341a8386798ce4da1d604cf8c12b4442df7df5b2ba763e0d1c17ffbdc2ebc16e2f7fbab75b7a347cb647ed3258e15031c4066fdce2ee65e1ce7ee9cd}
\pessHexLine{878637259e5bb93c454b6f5da3745dcddae55a14b48ba665a998fefd9efd75ef0af387b798a257f4fbb5e3e67346e83bda5cb335aa0bf98b8e7cabb41a55e0f50b9593ed550685cafb659506032dcbf307ac7858fcf2ef3af823cafda58bd19f522a3fb817ee093dc2e0072f6ab1a1fb7ef1cb7f1a259c0824a73f13093ce434f017f8e37bfe079e28b8fb13d8537afab0f8db3f0b5e407080fd60b8001f1a06}
\pessHexLine{31045214b7993c253949f54ba9952c422ad890420fa547480249ac6660dfccf3d846d85f473ed39816e30b6640c39d630424627724b3c8a912b142cdf85d3bdaa235c74b1326b151e0b05116625e46a51362324573d86e3cb232c27e28f904460ec5d4203e3f4b122efd799b3d61b79312c8e4981602f4f435f2a516d8c8448a4b8f92fdc0464a52c49f3f08f4db58b22b9bf554341468ed80ef3fff086cf1f9}
\pessHexLine{f34cbbaed22fd837941e1dd17ae500eebe31483ac17e9ef0947f2045ef42c5882bd3c7cd984ec3a629278e0e1cc0e013bae4855c4ed2295a2eae288b839e9902169a8e76009518beab04117d56a8b09a70a2d27cb42fb0f97c0187dfc20abb1dd960f1d38f46b8f662a7bfdbb539ad0569be02714f33a87938ae8781558a1f8d52defcd03107ee2c4b483fcc020e94da3c875542ca7085b4b002d36675e0a312}
\pessHexLine{1145ee6cfb3b99f2094f86a46e6ad7bcc17c93bb8e372811f9b15d3367ddea2f99ce789a83e4aee356a97f5ee99fb1c6e0467cc41f62c4af346ed8f657bd5963ae76060e9c7955ff33e46c12aac5a3a909facd9fe00d0b82a248d086ce22748a7eea92322e0c39ad478eb360c2d14ecc649dd78ae1a74bf8e184db43e88ce379cd95c19a084f4c75d7d39e3b674240d39b1a488e80722aa0acd78de36cb0f71a}
\pessHexLine{26be9293a4d1c70e813826a71ab0eb6ba29d9c5ff0c178258961c4c629fbf96197307b32f636a71284774bdd8143d01818819aba9ce5fb32d69809e2a52796b966d0aa9f34d25fa6debc780d2ae21386a6591ce3d6c93e2f00765920cd8226b5e21dd6b86f92350204b0bd8d170744b11b16ba855f71a6a7663e5e4322e4a4180443c0efd6ec3666b46824dd29a5247533d82062758b392c8a3bf85070479b0a}
\pessHexLine{0f257523b01f51f21ab7986a768259e2c185b857a987a1a6e8a6eeea75a9d05ffcf457c3862705c1104981615650b71df1e4b194a75d222e5af82a3578dc8a4f49f00952d5346b04c9f58b35156ba028c0f8b6865ccf372ff8ca6c57246b5c5bef7a6936e425236de11a2d429eea0deeb6c69698d2f0474d94b71bddaab7a4cf2dc5b58b2d9388674fd2a82e65a80bdc7e5e3ddd768a0961be027e25da4a6809}
\pessHexLine{a963ec52a665770e86bc04774dc6e1c7f51ddb806a852ed9ad951bcdeb7039454c7383825044b4415e594a88c6ba779a369d13a259b713ed4d999c7018a17fb8ef31bb599b0677bc19eec680a5705e53653ed166175cceea16a9a24329b04535c5ad53368f9b2b0ecd831ab3dc1cd259569ca849c2a212e37960b85a381774a882bd246f70b4ffc9ea0cfd1a23649a8e6c440eaecc9b61a2eb89a4c389cc4320}
\pessHexLine{a1a963cc3d3ecc8f8e4c0dd05b54c1853313920774e09604ba0b032153a4acaccb326dff297ff919876e7b69bcfb95d191afadc2672faee898a4a0a777c5f9e4196e59bd80c766616146464bc529dfd2aaa940e1aedb02a0db27546e3c033486dc7ecd31d5214cbd46dd23ea34727b053db584df966cb7ee90b061a95a11ad932dc659b7225ca3b6e579cff2e2f0183ddff6606629886dd5d6c7b39d856597cd}
\pessHexLine{89cbb9d72fc99a10d558de9ec2db6a39e8e7a203fcbb4eb83eeff119f5f9ea24f8998d29e1632c543a0fc98f3368639f8f9936ae7f37a2611ce70539554570dcf46ea9385076d9a0bfc2201da800fcefbf45836c879937e7d16afbcf532bda3cf6372e03fa6cf19f03ff07504b030414000000080000002100982be16b110800006418000026000000416e616c797369732f515241434d4d6f64756c61725265}
\pessHexLine{636f76657279576f726b2e6c65616ead58dd6e1bc715bee7539ce66ad7a2d7a29214ae1c05b064070a1cdb8a28353f86b218ee0ec50177679633b3a2a8c64050e4c27d805c16b9e945fb04bdefa3e8497aceec0f77b91445b9b561589a3d73febff33322cd94b6f05cb264618409be3d7d7ef4fab58af384e9d35c9ef2485d71bde8894d7425d14b79c51395f1f5c42faf79945ba1e4611e5f72dbeb3d79fc07}
\pessHexLine{782b81d355186926a30918cbb415f212980506296726d73c06cd8d8873de073be120a4b08225e286c7bdb9b0921bf358972a00afa440c61606c64abb3b2cb2394bc0701e2313364a90d7485914c8998e26dcf47b57c83266ee2a9331a4cc4c215299e0268033646158ca6b35f32c4bf00b086b965aaadc66b90de0f1939e446293b188c3c9cbe170adb7be537ada436f49b8c3e7b0c9c72b1f59ccf5376c811a}
\pessHexLine{3458ae781c8e17232de2fad4a976a2951a072f4444270c85bee0d2f043217b52c948a56810790bfde4280aee47093346442ce9196e4395396e29bb3e4667da1167e894c1e7bbf4678500ad78c13374fba7f8b9872ed7c271f7e60694817df846180bb7bffee68337c35fdd4fefdef01fb95630bb008fdc8cc71f7e0176fbe1c3dcecec28d3675fccfc062f93b22441aad917ce0b476887e6969fd1d7e04465e8}
\pessHexLine{31a78f93898234d2fe889e84369709a630476df661ef27d42f48b8bcb4139457fee4dffeed1f7b8f66c820e16322ab69f0434db5332009e2724214aa41316f50f41285ce04a96ca1d9273c493e81832f618dd80eedb9a3d4cca2d278cf875987e4d0918c28591d498720befdeb2f8e6669e893c16e976eb2247cc36c108bab30e1a1e1c978a92ad0c51e824e699e22007319876361c1632374c189b852f67914}
\pessHexLine{216883d708b11326b48fe75f39e51c75111860231fcee110f60f60b4e8013084dc02d438cc989d3cc32a603127047e98b02b8419f278fac859b7f314dd1b293e1e970e711c20976395c4e03e3c0395f24b8697f9359606b8fdfd9f991684d63ed97583e9868641d82f4f6f7fff57335bd514a58d5882b580c7679424a872db7507081f8ea1bf41caef848cd5fc080de0b1b33f18724b55ce74ef757d1e552e3f}
\pessHexLine{2a1d433100170950d30eb9bea9e809bd0926feba6b70d3eb091925798cd0ae32dde57191ab88ff2a8223152f5c00ab20d141c9730604c80270dab16dc72c36d80a40490cdc3bba76816711335838bd66fd7ac974b208742e818c4526c100b0b24f90fa6730182a4c06b2a808d632a52a25d8c85192cb910c7fde902d65be1c938e4d1d2811ebd21854c15defbb15bbf53859efc4a5b8efd17b774bb322e55fa1}
\pessHexLine{69d8ac5cc63e207f4bfe3f6ce41f211bf3b1ac3364bd8bd7bcd9feedaf7ff77ff2bcc1c0fdf4e4b3dd8a41a60cf6e42b6117ee5e0daae36010586c99283ccd13aa15f41f46054325f96558f8c91b2d8a2b61aae210f3c3c2f73e647edf3103380ef6967c089fc887c571e85c1d047e9f08f63e4ed00f24c8c17b4b38d008c1e316208aa30d90f03e7b74ee376081a884692701270bd753b136e459a0325380c1}
\pessHexLine{e1b9bc23e9ce3dc8d9ab2ae22bd4cf9bba4861f4cee9aa21d66bf46c9becaa43c9e40d31912d26429a0c8781356c9a1733228d72adb98c1675632a3f1e11576fba438c7ff36bee3be7653ae939367d8c334588227df1ac4ca922ea7484e6bda9d84d6a57ae4c3c01f67d266451b25a15a319a375012fe29661945e95becf51e773c32e3909fb4b544d406f33b37f8096f40b513ca6414dc7c5e1fb4ac3b33b35}
\pessHexLine{cc34c7892a461b3c32ae4857149cf928f1a848f7aa1d1dfa705437c25449857c43542ec402445a0a1ce0a86ad6a9bc29c2ab396d3a294ddd0973f7d36eee0e5d1e7e2d2dbfe4fa4463f53a65726a9c314cf3464b0ba2895286bb02ea17c9f931c95f67cd10f3645aebd26e30c3feb4bf91e785bb124d98c4288654d23ec6849d90fe3a5655a574ea9d52520f5b5059536f8e5a5453bfaa5adb43d3df0a62aebf}
\pessHexLine{95edaf5d3256378980627d079afdfb13b884d831aa3384d32dc032ec4265f8be51b4ee01cad93aa09c7680725acf760e28af5c2c2a84f81568b62dfad57ad9c248bd73ae292a889ba75ddc58faadccb92149a41d30b0e5001937727d636ccf56d1d30969c57253326d112a1bec75838587ef5746bbca130430838b31f1fecfbf5130adc1a18089430b4953d366e968fb20c40d3ce79527fcc02cd2b484c79241}
\pessHexLine{4650251ef50e4af8a421ddab163d876613d03498667651a44601e2100795628ef3fd9ae5fd23ba1bfc5066b126a4bc3fc6861b1e7c89bfeff6bd21f976184d38c682639ed637c2425b3cc29868bbf003148fb3068d1bf578352c1a735580b76cce9d2976152e233408151856d3c903bb9f5f8e5e5e6bb8f3577f5f6a723f708f3bcc7202f30a6ecf1a03e426e4ba045bfaa0bb1378146acfe2e0884abc807717}
\pessHexLine{7e9f0a46ebe481fa67ff93c6dbd61a8527783769d59aeaf08e5af3a776adb9bf84e02409833f96fbf260f7015b81bbeedecac0bbf6dd20d72c457fae5fd110723c9ad60a5ffb41a48c6df5c7b28917038d5bb51bbebc8b2d4d9f4daef5e04f5e775a926d9f37de021a8656fd56fadb741c45cf149c70142ecbfd4390e4579e2ade11e43a00fdff32271606db7d34299e5baed10d6f8b9737af7cde5a3eb454a4}
\pessHexLine{6b0cb9eee653b1b25fafece47ab992b772764bdf7456f68d595b7e26728cee83b6d8fb9e02e694c4832a31d1f43b46b72286b8061fccfc5291e5b5f37a926b46b0bd0de3176a9aacec9a550cfacb459d5995f65d370ee6d816dd63144d3b546efaf54684b22f2037f44c3eaf76e4f6b3154a2ac75ccfdb6d2d5968deb3f67e45b7ea05cb6dcfe56c459648a5d350e629d9ba5bf3a87766ac8bf4ef9e47eeff02}
\pessHexLine{504b030414000000080000002100974ca52dbd0600008314000025000000416e616c797369732f515241434d4d6f64756c617252756e5265636f766572792e6c65616eed58dd6edb3614bef75370bd929794ad376c28d266409a04e880fe6449b0022d0283968e2d2292a8905412670b500cc3d0eb017b96ddef51f2243b87a464c9b29dacd70bd0c6960ecfcf77bef3c3c8bc54dab2bd426473230dffe9786f}
\pessHexLine{ffcd1b955499d04742eac36b882b2b553190ab248f45717e8f4850f6b3c86422ee153b143a9b6f94384af1512cb213b05539183c79fc153b4d81e5204ca521611a8c4c2a60063288ad61a26022b695c8f04dac2e41cf19d41e73f652d91445858e533003930a0dcca2ba524329489dd05accb933a13158664509a83361409e3e866b695902b134a8ce3063c59cc962402a5269ac426b95413553a59d5e2b73d8}
\pessHexLine{464fac90857336563a314e217a292f815d5413690d678f9f0c0a918329450cece8f0e4a483c271551c877006aa8482bd9a4fb44c9a5cb08e308804f46b315795f52feab3ec000a032f65e13fec6533a5a54df3d7e2caab3d9297caeec53118e39c38d24a4df9818cc988a81534e74e119d41a18a58e56565c524a33c3859af6e3f13c6656f60c08e55e95ccdc5f52b44d34e4060be46df3da59f250174f8004a}
\pessHexLine{ccd5b7f87a30b8145a3aedd19561cab01df61ad16677bfff3564d1057e759f3ebe850fa015bb386311e5121f7ffec4c4dde7cf57666b4b996df1e262d8d2657291652875f1c281b48f7160a6e094def223552296ce1f67130d6994fd801833d492298c8a15ca7a914790658fd8ee0f28cb33286636457be1534f3641df9d70d4483f193dedeb4c93bbdf3e79c1b7c2f2445e8e331823d1a70b338c0e0e129822}
\pessHexLine{e52a64552426e8652b8dfc8d30e754da43b6b33b60aca10c1756e52c2ab18a30fdf841c44ece87cba24c4ead2b4ffa2626c321027c860a18fb25aed3faae343bbbcfbe8e30fae1d6b3ed9ae7c79ee6ad57b7dec7894ae62c52e7e8e24464a2882139054c249a245076914a8040dfe07b0398c1f01c5d5ff8cda2779e26d17b690b8c104cc850883003cb62fcc8f64328a4823930993a0f02ae9c49a8d78db8ae}
\pessHexLine{0a3c7f8382b9b071ea45f9885d21e3f1e1af8cbca4acac6d9e4ec50adbec865d3062a6679e76da8ccab1c34c48a14fa13f2826036a2b4a43ee601b6331638d7d197a2e6d9143df6befb8e13c1b726f6077aa557e128ed701a038bf446ede106293f943404e0c7675a60a44f9231926eaa4021b5e837cd487de941013f6433e42f158506e530c275a9ba5e18ac4b8689dad43b2e3f367e679ce2df674d4e804e2}
\pessHexLine{5414336063869ef844b7abc67b19c57c2ab5b1ae25a0b1da14fd7432f7f02a6a4ed72cf2d3c89d89fa5d9c6bfcb59e4b419fbe621f0f7d71c2350e960dd40c34e27c897cff83b6d41ac70ba45cefa292c2aaf8a2fa7b705bd2aec2689ce237581d421035b4102d77b0ceb6c45569d0a4ae4fc882eacbaea9bda6a0be41f1e8be66e15bbd7762c8697d026c5dab078413da0ad6fb43a2f3fa7601b659e0b68813}
\pessHexLine{07216e4d8e5ad4a4d0b29a6991d7587b986a8424209d29da1f0b0b33d0471ad731da610d0f0b5f6b04f33855ca804f598d427febe57e9bc495710102d96983d003800456044e8f6f176dde055dd30e9b9e07e1ca34adb9b3cbf1fa759b1f757b266ebbf7db0bc7837fc140eb85772c3ca70cb67a4837762f32a682c61e103d3c2361476956f226b38e8d213d2729de02de2b7dce6dabacea814d8272cae20c70}
\pessHexLine{c5df61968f5cc1d19a5df8f9b6c06b2269150a15bb8ac451b4d2e618875c054de1b6fb9fb3eb3a0764c892f6a88e4afa0f1de233b00798ffe17601b3ee13777003452cffa64f107cd8a2470d5e8b210d9e2b625cc39a70a43bdd3d79fc8caf2954155395258b94ad5413a8b68e6444a6d61eb00173929cccc77ee46f6eb128f9cfdfce6c222d8ce102b7e2a9c5432d4a13016aa2b7cbcaf7a7964b9e23ffb94a}
\pessHexLine{b65b2bd9b63a3febfba4e52c25a7bcc5b0cac09ab816237231e27c11d2b849b1b94026f3416b825e2f44368f2dbca8cd64e1f37a0f5fb072698cd3905b7d95c71609f1797d1847dde8fbb0e0bb5b484dd4da648ba88d179b881abc7bd795dd4051c2bbd6dc496188a34ed052e59cf5d8dd980c21bfc4928f53dc4d7859194a8c284b644b26ae28b56a3a866b1a56f84216166f9cd3e76d4ef5eed63c17653872}
\pessHexLine{d6288b5531d37b7ac6c6cfd9b42ae01ad9d2f4dee6e5746d2edcae5cc3a9686376f946b84ab798edb0fa9e14eeacecee8f3f575da37a31877b15cd46ba360f5df35a1073dd0dd2af3ffdd636ba5dac9a97a46003192ec3f817b400210f4bbaead38ab8148bbbebb53cc9e5358a972c6ac2efe96e1134a86fae549bac84d1121cea7b5c76fbec51f843120f278ebb15d71ad56577587bf1eda5906a066fd44d9c}
\pessHexLine{728461a30e954233ed5f5cefe91bdd6c79e1e59a5e993aec9bf46ff39faffe05504b030414000000080000002100824459c00e0300009205000023000000416e616c797369732f515241434d4d6f64756c61725363616c654c6f6f702e6c65616e7d544d6fd34010bdfb570c37bb754d63f5d4924a2daad40320dac0a90ad6c699d80bf6aed95d3b4d811b42e58a84387241027e0177f827f925ccacdb24f480}
\pessHexLine{a2c8f6ec7cbcf7e6d9b26eb47170a444b5b0d22667e7470f1f3fd6d3b612e6bc55e798eb0ecd22907dded393d12879229cecf0a13678728979eba45641707fe71e3c2b119a7652c91c8a16ad854aeb06e6463ab480222fc1e6a242106a0a534d8914960e66da80a35285972ea05c23b865e2db59512354d23ab06dd354922a38d53add345215d4b04402dbf794ce42aead4b60e77ea0a8d23622c71ef426b111}
\pessHexLine{a37844d802dda082b35628d7d6cf952424f54857c43808a638835abc42d887e5fbcfb0fcf069757dc478f8e1cf17be04006f6137ce607808e1c5381e443ea2b60771c7b10a1d38d81ff6ed1484e956171d40d8edefbb6410bb24ddde8b82807891a435ccb5995a081574fde8882ee14d6917258361c8f313235441a128a94503e1ac55208787e90b49bd6179fd7db3241dee6d111a8630591036a9a66dce1ad3}
\pessHexLine{71818a04afe415abd9c15cbad2a3bf42a3193c5e8a9cc87efd6166554cffe5d79ffedcb6794ee5b2a4240a0094a24338e51914f3147d38d7ca3a43e3b4f1cfbf7f8125338156d5022e18637c4a22ac2965dc39c3d719f1eac37493719bf5131f357a9e31c8582bcceab61afbf67e606160700082fcb280cd0e85c92a9cb90312c0113b09d94d8d4774c11d79f8f8000ca9710b372fbdd2e1e6f622de19a91a92}
\pessHexLine{acd1360d3373b8384d522ad5351662bdcd954169a177d649c56904035ea97f5d46abd4f485da5ce22a31ed47a6d1c632d7badf1ac727073d2b7123f43f03627a83934a1769e6e63a23da31e997918e63682dfbe0748dbfc67a8206de2838eef1bf83b0a4bbe3e5f5f55d1a4c6db0fcf8edd8633fa6bb748ba8aca0b248e14a10b2ee20fe3fae310807ec473d71422ab6a18c4b79e343eedbaf176bb644424b2c}
\pessHexLine{6f1579f9cfa977963f9794b0f234cf63fb54c8d320a35f3859c0147339c528869013d8167d42666451ba8d14e2bbfb80c873c4ef9d029268b32ba2c4d1544b4ef6c7eca8885f9e00e94bf59f4fd25f504b03041400000008000000210050c467f8240600009b10000020000000416e616c797369732f515241434d4d6f64756c61725365617263682e6c65616e9d574d6fdb4610bdf3574c7308484461eda0ed}
\pessHexLine{c1ad0238760c177052c7766b208140acc995449bdc9576497d242810144591de7a297acca587f617f4defe13ff92bed9d587f56139491403e47276e6cd9b99b7645ef6b4a9685789626c731bbf38d9dd7bf64c677521cc8914993441becee4b9a8f2813c11eaca4e0d8e9f9e9ec667e2a290e7da64a75298b41b049f3ffc8cceba92aaa1a6520a5b1b99d130af94b496ac3392966a0b0b581959895cb1055ce0}
\pessHexLine{8e01c4f454c093721129afa4c195566c5b1b65b162d9fccaf6440a2f9a5e4ba3e942b6b5f14e951c55b06e1732e58d313dfc1cde4ae93738d837d39e20d73da968958e2331d675b5e6c1a9f3b6863fe768c6cbb1d11d23caf9c28b5aa8aa2ec9877d3a9269edd2f3f7273257991cd1be54563ec995bfd82d3adae455b73c12439a38d82d7b45dece53478e0f7a226d9ed5f240947931a67378d2c33dd1ebc9ec}
\pessHexLine{381f685f31e0d1ed783f77d408330e9456a92e7b75c50051a174ee6faf10d6224211585925bae77096627408a8d5851428c4575f6ee15f100c84c99d8337434bdad20e1de5b6a2eb9f7fff91de64b8755761972fb3eb5fff1cdab890aa5375230af515162f4421542ab333896df09135014c4673c7e16b5859c9bd82a7d8d6f75e237af55cbee416e8b72844b7d5f0c28fdebd2571fdeeddd03e78a06d437cd3}
\pessHexLine{bfe9accbbbfb00e20ab8070ed05ed215293ed63d94d325eb92412c03eb972833f57163aff21eeebff37c84cf84bd9a1846415068f0454a57dec1bde1f54f6fef51f3319d2351bbd36477600139bf5eb1dd9dda66bac45878a784a02b96269b9aae3660cc6334db3b89457d322b5ef63738497526d73921ce3e0832d926ab6b8311084720c377ef1301c1204e23c2da01fa1e3e7047dbf8850748e90bfaef0ffa}
\pessHexLine{5ee5150c9a0151d8ae1525cdc74ff2ea0799c6ba0da1f15b46f1763c104563ab118ee2478d30627673951675c6bae1cb9cab00138fc12f2768925c5d72e85af9d9ff565d72474348c229dca52a7049779a7431069a5c55e8a3118da92b718bd1c11c6162b2189282857fffa1ae802fd9e72da9561db36b3a3e097b77c6603ab4f1366d4571a59168e4c310a55da13a80762b0b930dcd3516e3050bc27fd9774e}
\pessHexLine{1dd243061a1ae7fe46153d7d51bced2ce548a415012ca749e1c5982c345e905648ffd524a4739fb8c00dfcc5a5ce12d9c74252600fe3cced5115578865138cd861d470ce8956adc76bac5b381472d501fac833ed517d0ac9367e84dfb6a3d777aae4b3c0c9025b87dcf851ccba8e6dbce2bc3153934746dabaa81ad7efffda6a7875897b9884e4fafddf9177d9eb0a9c61e1807b1ff384cb9511707d353f0878}
\pessHexLine{435ce80e0bea99e874a45f9aa2e181e38198615d1eba68630b0f5687031a77633e1ce024d5c6c0fd9dc05de97c8ecb3868d0740f0e0a0881af70580a73758e030ad00cd483c221100e5939a750c36ca709d566fde4420a370c4e774e64aa07d28c6351147a08dc4edc7c2811a14f4e75298169301bd35ab575917978b835437a7527cdb3cc13f70b6fc8c5ea5ccc64c9b48ba88510ae0b89a7050f784846c17c}
\pessHexLine{6ac31b158c2566f16e558b68a1d1a2b823ab237bb14f5b74ff3e6532cd3316d6f851732b8a9ac93ce729d158b138ff59941c1ef8cc3370ea0a52488800b375573166d682ad656cc7654968faa9f63aafe8f9b99e888adf01d13bac2957f3138a2b05ebe664e7823cb2b0385664ec1435e1308917d735c1a225f5e29421111d7858731ecd7b7dd29dc26dcf58c1bc8081fa43b7c67de2f1b716170f5b531a73b5}
\pessHexLine{40e412889ec83296a8db614c304c529a4e070495c35cfff25b2a0ceb60ebeb89bab13416926511a772d2990188d629ea06198f16732127e05ea8fc7bf4412120a128f3f4746e7e5cdfae2f77747b1fdf25476d004af81cbd0970456a9a9fa816fee56232abe1c775507417740ff8f8830e800fd4d18f52d0695b6d206e412eb92da674afcb9b3bc6b7e3e219b169ca06d3839553a63015bde5b7712cb51c047c}
\pessHexLine{86f0674bb8fc1d19175885d5446d2fb9c64b9f93b1f78fed2ee7703d91d18772b691b1e9d3e3e5182bfd4197aef783f9aba743c9f4de4ec494aa4da4f2e6a643baf2d53767e25327c2215b3c40bdcf4987ac94a756393ea9cbd6f209bb5c9a04226944473636f7582055c67fb77e80ff0f504b0304140000000800000021006ccf494806050000c50b000024000000416e616c797369732f515241434d4d6f64}
\pessHexLine{756c6172536561726368526174652e6c65616e8556cd6ee33610beeb29a68702a49338b63787857773c866b70890ee621b0309d0602330126d13914859a2a2a445811e16457aeb658fbdf5c9f2249d216959fe696a249028ceef37c3f9a8f2c294164eb4c81e2b55f57fba3839fd38918935e5bb3a9d491ba95d12173231f7b27cdcbd7b6a74524a2b3f9bec519b5c89ec7d299a283a3cf80e4e2cd8b90491d8}
\pessHexLine{5a6450cd515b56164a99d6894ca128e5543dec3b19db186894d5b2aaa092a24ce6b282ba42651be506950414ad07b02ac7edc50d1b0e0f8f061c9495a5b0cae86a1f944eb23a557a06428349d3834afdd23aebc3c161a4056a172291f0f9c364e2d3f868d23a13e5c4b9be105646a6901afcfac3834c6a320f6b80c00f4aa3e7935b9929a15700441a313179515b719b494c2721dd284ae514ae80c92c83313c}
\pessHexLine{7ffdc6617c0c4bfcde4b5dc97ea3523b079260a31e3eb8539a0aaad1a6e670f4bac7e8dbde90f7d8d16030e85d916a8fbdf62f9ce34e1421bca6947917bf31bc33b54e1196601acddd3e460099b47049ab7b512a8a3ebe2541dc998b7b09e71dcd2ba7448bd84cbf8721f967c3bd573d76e9021af52e394745f9802eba822eeccb55d0e714f0f966b0ae5c315655c2af94f7c267fe1bb0b68fc630bac1ade73f}
\pessHexLine{ff19f51608093a03c46dfcfcf56f7ec3b037dc5b2f40448d82a2473db6d890702db444c0e559a0edd69057efaa7a619f599c9b344e04864381355eeddbbada82a4cb06ae0bd3c4559d245fde80c9e54c103e89c81217790cc7c036bcfe5794f42383cf7ffc752145d62fc9b216f6d405e26d40b0b1bf2694d7d85b188e36651eeb3ae7184b51577397c31b28f1e0c47a1a02c2e881b569ef086665175b859ece}
\pessHexLine{76612a65d5bdb28f1ca15cf3d6311c6f65e3ac61802b4b4b3daac7c0792640f9a6972fc1c82c317a568605018bd1ef2ab6cf2bec0cdb9a6e65830d1bcb87c268a92d7e5b4f654762e147958cd70da209385ab5f76a60016b2a301526f8a3c2dab9c3cd16cb637efd49fe2c4b038b2fc0966313b79e7e07f1fcf4d4547b7ba6da176f17de3dab72e146c4e2ede806edf633a967768e32e18df38de3b353281c28}
\pessHexLine{6f329353126de570b395c4e6c2b0d46c4e12a623d17425fcb9a4c9e2e6d731ecf0d98aa46b0287c341bbd3d0ce84129c2039e0b4c66989929086d4dda43e15d86f27695a228f20437868531c1ed84e6ed8349cfb72bb1608d30fe30aa3e2c5d1a0b4c55250122934cb517146db5a220838e2cad8871177eaeb63e84600cc57b55fd0066ff9d02349802f8d5738068583648babfbc860ba5575856fb5ea7c829c}
\pessHexLine{476aec9340495c5047d3d37fc18548d3d83b44b45183ea870fcefbb61418b677bd34d94c95eb0244ed6a59c670744551648fc0da7b4049dcdc4f44112b8d7fc882f1adb2d8e7f3f1715b58c4201d1fa73c38772106cfce68ada726238ed9418fd1c649f704b39556bf1ff8ecce01b1c6930d514ee3e8c923b6a8313b775aab055e71d85da749fcfbdeb093b3539ab727bc5ac45e8d82a0391ae30d40cb19b986}
\pessHexLine{011a0936f81bd099d248ad48f2d7a815c458d83f18ba49e6115729de3fc67047ea2f927c60a3b4c2fb19188dc5b8bec3a1de22e4cc5d9054975497638018682ef44c86a9fc6ad4dbc2a1f722a9e2150dcea265239cb555ec109bc3112d33f63f1716c79d016f4e42bb8f24e51c062ed105d6ddd1daea9d06b7073776038c61854363336a11df299d82e134c98bd2a3ce69eac588550631e71b737e35e82fb6b8}
\pessHexLine{6e631dad7101ee85aef653678b76a348e24d0bff5fbc96fe0b504b030414000000080000002100fa212044350a0000f01d000024000000416e616c797369732f515241434d4d6f64756c6172536561726368576f726b2e6c65616ea559dd6edbc815bed7534c17284a4a0a63293f5838f12e6cc75e07b0b38eed458c0d1c62448e24dae40c3d435a568a028b622fd207e865b13705da3e41effb287e929e333f}
\pessHexLine{14254ab2d23a31440dcf9cff39e73be324cb852cc82ea7e954252a787fb6bb7f7222e232a5f2435270a61453ad640dd5e9982af641c89bb554672c12323ea3055b4eb62f782459c1ce1995d158b36b3d7df23bb24b229ae72c269c16c91d234abf27829362cc088d8a92a62463549512882448b963724a6291d18407e46d01ca174cc266dc924437ac2091e08514a92203518c359f3d213949e984501eeb05c9}
\pessHexLine{942865c480b6e4b05f05e4c9d316a719533985e5d383f3f339fb6a7a8b9c71326f3b8d993ca65351164b5e9c6b8ecd75c3e8683a90497c70cfa252dbf08671c5f612fbb09b8e844c8a71760cca1b1d66a4ef4bca8b323bd796ec27322a93821c261c1cb23b606942f9a948a75c64094d9b5a5771d5c69e4a2186c19b2442ce544e5b1c0226b2bc2ce820c5b0e81786cb7e4a954a2260aa58118a5c2b93d1fb23}
\pessHexLine{d0af18305a28f2720b7f5aad3b2a13cdc09b282214d926c7892ac8c3af7ff58917c357f334c6c7f8e12f7f9fa820657c548c6151dcc0e280a694472cbe60b00d78c43ba018f36b8c3f039562901cf816b6dd3aae1fdfb19f9914e4f68a78983cb0fce517421fbe7c99a84e47a82e7d7d5b67a4329aa64075fb7a2e632ff06d702a72709ab6545b028224d0fe0cce24b7f045dd24397cffd138c33ba1eac612fa}
\pessHexLine{ad562ac059848bc230f866f7e1cfbf7c4376beb3696c0809306a504e1ce58ab40a3e809fd4f60e2a044e04977d6ef08003e6b898d3b54f7370fe8268bfb18fa5a9de54c5047c669f1ab46f56eb19442266951cab24b92592a0cf1a9c144b97f132b91fc05bc844b6844f2b97c91d941f3cde42b2cc1683433812de2544e6629a33c809381e053c91cb2bc80fc8a42c2fa6f8e58f1393367f8264d40985e2de24}
\pessHexLine{191c4254eb1272b3ff69e293ed16819f84c7ec7e2f8144f7662ebdf431813b2fc8f60e194c812e855a7483dfacd020a2322697f0664ca1d49d829cadd70d823017ca911c02c98d118d640b5a8503285eb10a7a4121295764ecb68d2a0bb45ec0a0f7b2edbda345a06ea132df747a3eb2f36c0139b88fa00d54752580525c4a9abe75751598841245257c446efca00772a068a753f2aecc984ca2739ae5298378}
\pessHexLine{9ba2aa82ca3f211cac10fe55da58ebe4847cccc524a4717ce5b456a8935312368610ec21b981d7d198f21132024b08f8a2fdac0fab226323da6ac56c6863fd2189a1de7bdc150060b7b4e005038c1cefbcd07b550155abcc97ec6bf6acc0d8f123f4a031243778700d7fa80a75bdb8afc569476e262c07976aeadea38212ae0a59ea1a8d0b9de7edf9156ba99014fc38277cae5ffcc493a190d92c1540c09e51}
\pessHexLine{78de94ce6d699d8899b5d6cbcf401b17a58c1d424b17725e051701de699e784414c1d06ce26de33cde6ab9439e570d0e7b8b56158a434dd0c3977f54cbcefefaf9dc5b9d2513b4359c49b03b8ee704cd9c825c713914c3df933d482e437e5423f78625277ce7bbf53e1f81c94b9d8eced2e56726e759db3beef4db5e0f7ee1a9e7777a9d6f5f56cffea7bedf81ffdfc2737fab6d569f6d59d5766baab918cc59}
\pessHexLine{71d4810dc87e0f98d84d3fac76582d18415f5709dcf07ed30d7dbbe1ed661b1cffb39a15263fe66cf8a1e3f55e6ca109cfd0743c1a6fedcec34541b5946b84fde0abe3b8eaec2c09a30dcc9a1876ecb7973688cf8103bb871c270fbffd73c668b773d83eebcebe1f74deeb3ddafae70fbffdcb9cc452e93a700d36810dc42004d08bfca45f4cc64c32106030f9c11de3855a57a898a14058433c8402be69faa6}
\pessHexLine{975bf6e43ab8d3ded48812b181e6a957db1a6401af58c77ad6486ab44dc6d88622d45077e235fae94ab45e3bec49ac0044c46233ca6886955ab653068b34757edebc11014c03009f9595e31bcfcb122bdf0cc37b1631ee9a00ec986c8323402c7ab5ce036520d0736d34e0ec0f185132631764c93d736de99d8ede19e53700db607c7051d6d97b8d006bb68f1622d3393933a2425cf881e387b7048fe5686903}
\pessHexLine{8cf99a153003364c22f6dfde9920647650d58bb77700ab23705ec2d4a4dd614a47ab39afdc76baa811163744f6005d1d13937480066132304761153c25d788df5db73111b518108b42f8757102bd31fe4b8439259d863679769642603d21afb5b0a68dee74b182a11c866a806c1f4183ee4ab657169b2d645468d4c1b7305c8f24e9bd229045ecbe20d7af6c1d9a4f26bb830441ab95f0282d6356b332e1954f}
\pessHexLine{dd24ae9694a3cacf255af258a43475194ce0c4034eac601d8c317ec7b0b4f8412f69645006b302a2f75880e4082ccb8553bfd36fcf559a597f92ae2ceccfeb09798ec33498d230c02781f19f8b55829717a474a878686b9b2735069e0bbb81e29a0ce63203a558ae364830b76d02ec35f734c950d09a9d3eb6e899c0424f24de6ccad2f515b5f5ed38a2070e00f808e5f14326a3716124bef01d9b48a8e271c0}
\pessHexLine{1d6ab24dfacb0214d691344563ae0b9b75ed35ed60b0e63a48d4710167a89a4730832025379c05265abba690c55cac020d99c587229d61afcd04bd22237d069d9a676b54ac4d1046bd25ce01fd6c51fd3fe710ebd365329a363f2a6bc509d35043c3aa453f206c4639982ad548bc908336a67a352b535c351f43ace5673a53241bc259c72afe7dd8d5ccfa153b58f170496d54c3f1bcf44de5ffcfbf8d92476e}
\pessHexLine{c6ade9a415b782fada4758ada92dd76557d7bdae4666bab8753f43bfc19d5d5dcebace185c71aca95222ba82928923fb9151e011cf9b2cd350cad54133e46995ccbc9fd17b9ce8bdc1d44cdf7ee39d5e006166cd5363315915ca0a1f6f949c8d045dcae87fcd4f9b9ce66799a39ad25cfed97267f79b4b09eb04f3e5e99327e414609064341a57438abdabc60be9ea7a1b7a26b409d675d7dffaaa9bb9beda9a}
\pessHexLine{8c05401bdb58332a470987829728924b7107dbe9003ef445b66baeeef614bb479c943823c73bd57dded3de96af43240bbc5ddd26fd4fde92cb3e0c42bf7d6baba83e2bdbb34b41785951e2bd9267cafc3611358a498dc2b0c14bb68dc1d0518219396d20828d1918e83036a20d44d87ef8f56f689957bf95c064d02fdadeadfefce479bd9e7e7afa7ceb2b3083d7000d95bce57f3571771c8faad08409628082}
\pessHexLine{b0605d74f7ba275070906886ab1e771019ebbe6eafd92a0815125a908baa53d3fccc96d8153373f5871827b32ea94a339d403a496a9cf7301d4c1f5feaa8e665d0c68e82725a0e406eec80aa35c4cef5973a91967170eadd836e3d504853c22c9a0682332cde3287e286b550f30d33118711054966220872f480af09b89059c8cbace2b98bbc6a1d480c432e386723d38bee4d8b426e761dce691d44e0acee6d}
\pessHexLine{3957857e0d0cace06b8ea5767593770d17afe23cd91826561031830ab4902db58477e7e3ebc0324832956c329f518b8d7baffb7d58b55edb8c2ab3531664b92417f5d26d8bfeac1abc2279a9c63aa29ac05d42636a869dd06f5f2e2e87edcbb63e3367fa0d4fa13ee31fef6c27dfed9e5d197daa83b63858e8dd277a374e6127572e67c195ad16e331feaefde3e47f01504b030414000000080000002100c31d}
\pessHexLine{a9647f0800006118000023000000416e616c797369732f515241434d4d6f64756c61725365747570576f726b2e6c65616eb5585f6fe3b8117ff7a7600f282059392556926e2eb72990cd26b8227bad9b1cbc0f875b8396685b884c3aa41cc7290a1c8a7bd87e803ef6ad403f42dffb51f2493a33a4282991b3bb073440208b9cfff39be150f962a974c94e252f362637f19faf4ecfbe3f5332d5a2143ff04921}
\pessHexLine{de2b7dd3cb5f223be3cb72a5c59b5536136537e9f72a5b155c0fe7dcbc20f082ebeb392c13456ff7ebdfb0b3821b93a7bc604b2d965cf3325792a9292be782a54e3f5b58e96c9d975218c34ab49bf112a97a135e70998a8c19142d4c89a2a6f97dccdea872ce4c2eee80566bbe313b8c17051372b510a009587299897b786ab5363d2e3352cbb32c4733c0a869c1cb5248a020016c65e0e7644364b72b2ecbd5}
\pessHexLine{822dd167d8077be75ccf4416b3af777b922f8459f254b0e1f9f5752b48d7a25c2d29046a29246b6e5d099e09fd8e6fd4aa64dda96a2f0ff9a6503cb3922e729997e274228a9ccba12a36522d72f0a2227e9ba7e497de905143add434ae177b12e8d462b9b2e13582367a469463b5a4bc2cf8fd7782eb72227869d8e0700fff9e105c89f4ad5842e0f761bbd7cbc414f2912f040b243b668fbffc2364c727ec60}
\pessHexLine{af1fc8681046836f8844f32c5f99364d72d497d1512423f811ecf765e8588edc13962caf5a9f29487b93b9c758214ab64639edd8739dceaf20f9f17b261dd5942c0265493f48404f04f293303a04add13ab2661e016d7000eef6d760c7e010a8077bd1147fff0e962a434c9725810d808c9c97e049f2617f2faad79d07b4f18d73cf6adb6e3c8503cc8d0eadf6d456e9af0b03c6171c0299b58fe857c39ec4ef}
\pessHexLine{450929a47a6ba78c2881ae1fbcea5be30647983078be0a2192fbc438e569a9749b1392eac327a3ca179461d5c8b0d783aa535a40c5d5d03e86225f41116795501035d938b747f876c7758e781e4f901076e61cfac16583736b605016d28cd5f4b76c80be0703405d30222793fe280c2b79c3863c9bd51633c27de4e0ee38ae1a1c0e172d1600fd08d03f72e81f854ec2917bc25225ea5d539483524b964ddca5}
\pessHexLine{05ee08810b291a59b88f0069230ff7cbc89a79145a045c7a0fafdb4a4c8796617415f6077baff65f1d0c8e92830816de85fdc341e24caecd40dd2304ae137ed6105ee5be2d7b9fecaef0795959d7909ef83dc0a7937bda906b71d4963aaae16a4db2701d115c470057c6c43d00abc103f1bf8ece80f8141059818b056bc3146490bdcb212c08ea5ea1f05893aab467da57a228be6227bf676b131742ceca79a4}
\pessHexLine{aa5fcf68b3c7bffddc26de1dec35b4ddbacab1fd95faf59f9686fde5deb04dd38abfb22085d72b61f26c252ef8222f36f1108ed9051c07da30a20f59a01f802a8de1642a7339831512efbad71f642966420f11d6575cde98d89ed560c77d655e9cce958263308db3308c9308f85ee684a359e86bf05a302fc47337678194e987aa1fd0f9870b2ca6b4d42d018f7316f809e098251f828e40878f7fff57d2bf05}
\pessHexLine{8fddd400949e0cf63c21e0821d9313d84824f5b6c3febab1bd9bd07693bb9a71eca0144f20ab37c0fbf8f1df440a01498e1f7ff967f821180ca0a9d2efddc33d340a5075ebf660d3ee1cec85be9de5b2d48a3a350c45a6d42b6c76f0f6dfffb0ccc0acc57e943b5dea7ffa96a98598714b4a35c1313a7d094a5b0e59554e9a92c5064436b85d414d88b9e97400b80e3dfb137298d990def94a2aebb4d09ae7a4}
\pessHexLine{848e61d21ba71c32d8d4e984b4195135ea3ec63a7851d4844401d45297863103e64632224cc733613e01309415b15eaaf5184e117aaae958dc2f9514b21c6339824ea9f4620c8365486f450e03550e78f31a4fd08366fab7eb037ebd663fd66a61206de98070047bc4f53a09776a3a30e8a7968b09f5b62e6091a2c5aa4097f0011ec1f427c50c16a670a86f3913ed643da66aab8a2d6cfbdff0785c79033da5}
\pessHexLine{2e553faf07ea063ca95e7fc0ba852e1a345b5e78025609d080fde93d4ceb70baf1e55264c3fc4e95be5f3de7b366041ad4402bfbf833e38f1f3fae4d04ad6087bfc606601678173866b7afb7b40a27e2ffd15382aa33fadb505c56ee63eba726e8bb7a70c6ece9d27691057fe4659ce5779843238a29c47b1c3275033b38c6177873fa2246f6101220c1e8aa6155a31a163981e7137deac56e899b296e7eae43}
\pessHexLine{7e9be1b6ba7132f0b43a615fe8e35359ecc1493b2773bb3b7335475c200da1de2abbad2f9b2ee915a5f1a3f6b5c0d0b9660c5741c9108d043b4fbc5a5ce70f34ea90bd065ec8605ca4157881ea1feb7c364778c4c001faf1011829359786994ada0dc9e9bc8ec745bec84b53858a30f639210247bdd1613cf09a70c608d2305e93c9d5d1d7354313729e3a182f969a917be5b85cab31362fb4a072e9a652342f}
\pessHexLine{9e1493c09a3d61cf4213c79e054f0bf5220bb5b89aa3689f69519319a6fdca81c6e9466ca91253b839dae9eb8c5eea007a192e69b14d29860ca4d617c55a3855dc4a4e559135457a52ba555cd872b4370c7b6b704bee0a01e443189eaa457b1920d1f5c14eaf33982366dafb62e7ab8b1cdbdcf66f3fb1f5390517fc6db3db834fcb70fcdb46d3b8e01351984f9b6ebcc9cdaf4b31d5e7d3ac3472012eb8fbeb}
\pessHexLine{0b0e6c93483fbf7d62c8290aa1ccf9e1c0d59b6417f100eb493f54c46f7c9bd81224fb564b4a9d143d2d1af3af93f6d64b7b6e71cb1892d102305e43832f8570358075e1f8e9f4455abc4a52f76970540a3a50f64cbe87ae4744ade48b2051297d868ba72aa9a2f0e898e0973fec6d413b1276a26b19ef3f64d05bebbb819be540f379c7107e0e43f85299bccceff27253f171a43c75ed32e81ce46c6374491e}
\pessHexLine{7a8d13e47cf3399c4d2e72f3ed677005db874ac84bf7148b03144ca4a4cd8fe97e826d84cd4e20e75167bc71bd1572b7da2cee768785e1caade2bc8d0704a6178f889de64b3553db2f01f600a1991cf434de389b84bd6af44564f4bbd2891b90511a896b37893c38fa55b3fa459c505c3bb4d4b8a92dab8672170837e02103d0afcc9c20ee0cec0999e1ff4bdfb0ff07504b030414000000080000002100eb94}
\pessHexLine{a428f5050000b010000024000000416e616c797369732f515241434d4d6f64756c617256616c69646174696f6e2e6c65616ead57518fd346107ef7af9822816cb21872a852151a105c910e09c495ab0a283a456b7b9358385e9f7773894f3ca2aabc56aada37fa50a9ed2fe87bfb4ff24b3ab3ebb59d10ee82d443246befeeccee37df7c3349e7852c353ccc7956a95485dfbe7878f8ec994c16192f5fa63a17}
\pessHexLine{4a09e5a5bb561df16cf29d50faf14ac40b9dcadcf36edffa020e33ae541af30cce7996269c66404e40cf04cc05578b522450f0b40ce1792e6029cb0432290b28054f144452cf60ced51be5f13c31bb64994e53740d4b914e675a31e071bc98e311b55066855e4a508b39cde09e58ce0b5ee214998128d52a845bb7bd9ccf852a782ce0f8f1c9c9c64dbf6f4eeac942e4ed1d0e251e0f7d93a37aeda392e7f1ec}
\pessHexLine{295f82b1f042c4f25c949597cb9c1c2f348f32014ac43bcc795e2226a0629ec3009ea64ac3faddcfb0fee127fbf048ca6cc7d38b450e3e2efcf717f341ef030fe02d2c0783a5627c305829160d069582e17d9c00c884060d83a175b554b052502933b5fef0a7efa713e0041cce81c894803b414f8718af8508fb8ca6a34f4d1fe08244c46922c0e7ebf7bf4501bc7d0bedec41c08c1f8090023a186c7dd5c1f9}
\pessHexLine{c4882749f3b92c532d3efed6a12e3188eb0f7f190cc60cffe1bdcdc5eeb03b6cc2f1c4011bd9f56ce3eb9476797833598ab90167ac0a11838f10b50109c03778b95706707c97090adb4a853898ead970e9463859d9c96ad7e4c000e26fc422b0800d7de2e27129e5247c926b311565a84486e411c9c9626e97b32bd754aa89c94a6150d07e00eb1fffd8e938964a0ffbfd9bcd097b77892a5185abd33c5918e2}
\pessHexLine{d2faa9c84589997191e653bb1996a99e19d8f33423d0152ac39867198cc80943a61af3979ff8d45888658ef6c84f3a73bc8d39aa0db9aafd6c7902ae81a250cf180b9c96d7db9d81aa63608789ca99688c4450758c00ccf8b980234205cf666fee479531c061a10c1e6824f8e82d990e1a33a598a42871c8cc0763f6606c296bfffef9db1e47e659558377849975256eee2faac6f6ae6f90757c18c1d7f7eeb7}
\pessHexLine{2f33c3d3211e9b5e1b47a3372c3bedba8f673c9f8a9dece8f5fb4410bf65483fe8dded782f97303a0a0f4eef819c8b29f7bc735ea646f72893e456329de1238dbc4c5259c8a5b645e19ac8b26b1498d68f742323947351d2090bdcff24476505631c130a5e52d5405fbd9e791e7a46d88ab04f69d5eb152844386075746044334589625cea8ad1ac7bb08a40cee2998809cce785399cdf543fe7b591e2ad15cd}
\pessHexLine{3902abca5808442d48344425aaf5edd4699642d4503d196a6747b057c4b7dd95152d1495bdb3c5c4a2cc836673f5d99ba36047a968205dd5828e9f50b5635742b04274241f6edc00a73f4d19b97e36ecd48ceb6781ad28f6eeb579569b0e6c993170d5345b5999eff52a37d06e30c25a32e72855a264dd610d7367b04bf48ddecb4b02dd08b6658445eb0ca493eced3e20b4eb1ae8ceea1bf8329cf3a206fd18}
\pessHexLine{1b1e54e45f4998c8db33ea701a8728d53bdc512aaedfffdefff2a68f9912f4be6a64da66b9ecc871cd39b1e2b1a6009513c3fe3ac9fb68665c27eb060979e41828238d38d256e425ae215f3cda24e706f736a9b7c12cafd1d05788b37f152d570e59e3e46411e9aa10a158e94bb71282b67a8f83b0dfba7cbd8fcbcab9acfe0f97472e7f9a6ea29344367d70ec24075fb8a12d7a58817489655796de9636639a}
\pessHexLine{8dbb69b337946c6f043aa9170cc75eabefafd86b572f3a958a8a14f5432136da637136c6838bbaf7708ff8ed3676ee61b0a0d6c4a04184bfbcabd90411c564cfe5955dbe2136aceade128670650a63596c75caaa54e0eafa229fc82cf9948d636c5e45f28dc89508dd0f971399d91f481fc1d9b282b5ac60064504b8c1bfc852dd9472eab71c510cfd0ec1bfd8ae89c13e5970115849753deb81159a4666dae3}
\pessHexLine{72185d61acedfd2edae25a7745fbe5d48541393cd8e2ce3e9caf0bc33ea4af9736b7f337ebdede196668bc7796d9ab6dfb1e3d47984c2ff499152da82346b2ee755a56fb9642bfa39adbd4d80a39b579a6b8d4bf015cb45d345d088f9ab874d84b3d5e6d68cc0bfca59b30540d76c8ec3bd69d2795db78814db9e377dd44e27efa7fe9cff3ff00504b030414000000080000002100ee55562c030500001e0e00}
\pessHexLine{0023000000416e616c797369732f515241434d4d6f64756c61725769746e65737365732e6c65616e9d57cd6edb4610bef329a6b994446406bdc69101ff15086037aa1d20400cc15891437161924bed2e25cbc821287a701fa0406fb9f4d03e41ef7d143d496777498a9268d9e82181b8fbcd3733dfccceae795e0aa9e1b860d9527115fe7c757c7a7929e22a63f21a998c528fef815c218b45a5fb3123892593}
\pessHexLine{185f6124e628979ef7e6e03bf8b1ca32c891a98ab640d67b219c089d42c4ca92560ba6f91c41d90050814a890744819070a9f44129798e9e66930c07c08a1818a82a8a50a9a46ac9732c34f1b358814e1172a6ee209122b75f2cd215cb80622f297c8953ae344a052201ae15445c4615d7211cbcf10a96a32a5984303abfbede48ff13d7053945e589120bd85606e5055b928b9e8d6b4bb8bbee88ceb05078c2}
\pessHexLine{eb1fc7d95448aed3fc822dc015e5fc1ea34a7351d898465288243ce39159617209233e17fad80ad289aca9037ce2452c16a7566b0bf50a51442227298ca4a4bb6572a6a719538a472cf3e64c72bbef2f4828056fe1825483d5afbf07e0c7f4e97ea5e667bcfaedcf850a332ca63aa54571478b1396b122c2f823921971c443f28b4187f881500aa903cc2e99cd1ad69b9ff0334a01b331f8a66f68f9f12bb0d5}
\pessHexLine{e3e342bd7e2dd480bd9b7589526339a3206ce6a7949e448d1fcd66381225096ed5b389901f49e8cf540820122f13942d14423bccabe3d52f5f5fc1f0086291335e1b01617790326ea0bb950d4d2bb6b6241249f20033903b2c514372ba09f7bc18133a01d4efbebae325c5fca1b426fefb826a57671398c250a7f84f6c0e3d800cf57b82d5a2faeea0514380c9d56060f5edaf76f5b6142a2cf0fbd5b7bfc936}
\pessHexLine{67a5a5df1d15a1b3e82647a5a25248b0f16efb09880dc04faa0284c95784139b5ccf8409db89d1a3a06527368f4eb6a0836f35bac5d9733259f756cf1ed26ee4c38df3135a135b6b9717c935593a55e1f6ffca5a1589c86217ceae3b02c805dc3ca939653b264cca686c26c611898af77abf9646a267320f6ac7c9d8755fc9b8dceeaf760a767a0c4c252dea397ded0830e192a72ff6cbb44249f11973f36d37}
\pessHexLine{94c811eecd56d37fcf11fbce84c2a9230dc9127c1a967198df998d75c398b48c1a6f5d824fb30e9ddc2383721dd0145fd11d485754b6841bc331580307753b9a0245a2984af8e1b0a98f38a43bcf4827e0dde111c824733a9b2168c7dcb34adb13a9e9d4913f72eefb667c04a1bd28edbc83870016747dac656493aec43e5d4577a375da7ec6137d6ec9e88b4dec31ed5466bf406b4d5d0a4ed53a9d3dba9a9b}
\pessHexLine{f91a3b185a0ce734171ffa14767c83ba6c46d856b9fa45f142e97802e9933793792914eb4e364eadb9492070736b3e3cdacd2d85792735231f660a5f28b85f9afffc9d8882708afa0c6ec6c1a0c0e97e44d0eded5a105788469d4eb49d226cce9d6deccca05d519a92d443ab41f6da136cb2bc755dbe44f5a4da84fbf71f3b6c62ae91c2bdcd30d1c6646c07f54ef9ebcabb0155c3b618249fa61d0a17446fc1}
\pessHexLine{9b23d26d75bca76722f826e8340831e3790d70936569306ddfd1136dca0ba74d3d6f4f24f948a9e46159a9d43c9bcc53252021fdbd75a8efc5eed4da61cc514ed136d1eaf10f13bce9ee4b7ae3b60dbeee802634d7026da0fd3d5047f6611bd5537da374c33658b7d9f8b033c7585e6644ed97db07b27e6e6dde16a53d552fb809e6f6bdb02f937947803a0afb24d81788ebb33ae43ed2fa25d0fc6513d6d8f6}
\pessHexLine{65ddb129b70f49c3bb97a1ef8af0a0bd23da39dea86384de14c5356db7e4bdea781ed2ab82feedfbabe63f504b0304140000000800000021004d2aa759920600009f0f00001e000000416e616c797369732f515241434d4e617469766552616e6b732e6c65616e95574b6fdc3610beefaf989ea2ad6525f6d18e83aef38003248163a7971a0b812b71576c24522629efda6e801e8222b916287a2a726880b640}
\pessHexLine{efbda7f7fe08ff92ce90e24aeb4d9c1681b37c0c67be798f44552b6d612459796e84491e09292c1f4d782998fc5a8aa9d2d5c305cf1a2b941c084f7d208c555a64ac4c1e4bcb675c3f62421f6a35d3ac1a0c6e6f7e014f39338de6394c8464fa1c34932f0d2037b06c5272c89434563719b14d600452c9cd5acdb9de54d34d3b57506b51f141ad54098de1066cc1c1b08ac344353247c6925971c6a1f118919e}
\pessHexLine{d74c33e207cc93cfb46a6a7a54975c278351ce6af7242b94c89065c624688edc1df569c3a46d2a3c99a17a5c039bd2ff9c6505545e9b8a4b9bc0e6ed814420a6661987c387c7c7c9f3a3d1fda7cf1c9e23d273a06a2ee163a6841bed0bcf3d86c39e2ee188e5a8f41ae5b16a74c6ef0b9d35c27ab1eb1e81075c1abe2fa45f8cca193acf16d51336874332f30133c5003d90a9aa6ebc7f0c77aef12cef97cc18}
\pessHexLine{72f7e08c69e1eea30a76e0eaf54f433879c6bfe15a41351e0c723e0504aab9311009a44075a11ae2e2285815dfed4174f5ee77919cb1321689304f6c62313e4c4a7c8dd3e801a2920601a4cedd0699245b57effe883166f8d0cb41b70adbe49c18de68d644378802a6ac4457472fb9456c488e3c3da73917b3c2ae02de83fb8ae266914864757c0a5127afc24dab640502990c307e148647cb290d31b96a8256}
\pessHexLine{0c3e813dd8ba1d553b57af7f71a226e7030083c9054a96e770e229e3a5c4181548595d97e7310117ac14172e3ad20bb47c6c2cb33c65f8c0a36a8d1ae73c13394fc964310a00d8c76c4a98ccfd111acc2f56354d853cbb7ea4a6479c956364a2e77042eba46acad4f0729a9a53ac0811467f923163530c23c967a871ac244f737136eecca3f9b718563c77b0215aacc4c510a2020f3efc192d92ed3d0206576f}
\pessHexLine{7e8345b2458172179d85b77d272cf6ee2c8d47b0feafb9481d848c85a0c890354a85bbbbf79c1f5256963e9a4bcc911da04c895a47ce0bae393e6ddd890882639787c108623d8ec255da119ba6f27a78d1a4ca6a1c8d77dd0d6ba3a33d454c3142b2e73547cbeb3c9d0a39c65a29e40ca28e26e01e269db8ce232152779ca21506e6facba5910b86c5b3207b448e3ab0dcbb411c3d9e36922f2cfd50e8df0b9a}
\pessHexLine{c209728957558d3b4e3df70478bbe1e0169eaccbdc756150c4c5ad31308b4897f4b8d2d3d6a3fc0cabb8215c993236d4850d814d65b12ff0a6dad8ea08f7a9fc40340fd50e9fcd307cfcf17c638eb403556131e9ca2008b9b46f5bbdbaf7d19444ec404fdcd5dbf7738aed1618ed7ba2e72e0b26811217e13cb8454d2c43fdb1a4663cce26582583722668179c5729a9e072029987f3caa7dc04f96684a0d38c}
\pessHexLine{8eba5d16307497cb4db6c4015d5357daed3ffc855e9aaa32ef38efc20ca966d7ef03bbde355fb0cc9256545ab0b2617748e947fb62bd7a0a51c67d13c1ce444a9299b1650cfd02b6d0301fb9df46630dbaa676394223bcc0847a05276d6ac1a86d6bd44376e0320f96bbfae14708fd7504b9db532c8e10fa7790c690686c340b8af71a4707ba5a74573825a06f6a65c0a5061295dc3e46de218ac8aaa83b5224}
\pessHexLine{92df4298bb3449e52eda7df261288584226c9163b4d28da80cf2d31ee6a8c6550f34f99cded67bd8275849cceba53b519a1fcff06c8ee38203bfd489d2c91d5cd34414ad3237ebd26b7608200ee243fac7a218d31cb9898329a8c6e260c28151b42969856cfc6844d3a41bcffc88973b306e3e23871d325b7cd663e4ec1587a5041f07087bdd57e9d253fffc0acbbe1e7b31c1f83e54e622b7c523cad85eddf8}
\pessHexLine{0c10dcd7eb405e6017fc34906b35c425e9d59bef41c41d82790f1bd9f3a12b3231546c212a6c3c250dc4a78dab2f6460b770637a41433ad9d5f230ff7a0be3048f2d2798b9316cc6d7d45b8f34a724d9aa764ba484bf7feefdac2a1f7bfda33b31fe1b7edc043150acb94242f17681126f700d0561b1248e6c3c893377e815f0641754312e926d47178582bc6163341744be080f6112f79b45360c1da02b19fd}
\pessHexLine{1650238a30c55ebabafda9648c5c6fedfbae6e87226f3884eb8179c835143414bf7d9f7fb9d62ffa24db8ea8d738d609b61d97f97fcc7ddfbc1d83b1bbf9aa5705f25e1d7068bbf624e28bb63915d76e2c8efbb1fba08a29b85a2ae421c8283898a1ff2edc1bd7c60e1cd0f6c3001542922d77db2b2b0e5e4c5dc2345996e2b83a7624cbb672bd831c245b403886edc70856ce25092642054932a438a0af9403}
\pessHexLine{84e4e13a9eb0d68e0891cb939bb8b9e6c3654e7f9ff890fc17504b03041400000008000000210070e3944cf10600002811000022000000416e616c797369732f515241434d4e61746976655461626c65536565642e6c65616e9d57cb6e1cc715ddcf57dcecbaa3515b9476649880942dd0802dd3a402d121268de274cd74c1d5559daaea794831e0856138db0059065e2440922fc83e1f908fe097e4dceac7cc}
\pessHexLine{70864a1c0a0287b7eefb9efb1855d5d6053a3342afbdf2d99757672f3f7f2d825ac82b61bef623d5325c281fac5353a1b34f4d9073e92e9daafe1bcfe752f8c6c9e29550ee00d75b650abb7c29ea5a166fc49d967e34fae8e9cfa8b54f0ecaa96a5554d2044fc21424c82b33d77896a2203ba3504aaa9dac050ce14d4272ada42e46fc20a6a1111aef70f629c49f6a7127354d4baba6d2933251bcb245a385a3}
\pessHexLine{a50a46fad6ce0ca2d651887e65f4f4a3911195f4b5984abafce4fa7a3b55d1f96b298b91ada5a12e7a8efad2d9b913157d2c8d97e730173f9ce9395210caea33b17c4079236a4987d217356f67ec522d6ca0fd1c3e50782daa5a23637409cdee5cb9501662ddaaf353fc2ae85ccdbfc09b40bc7e64ac99daaa6e62e0e4e534286b5af6975a78cf951b7919725bf30b55627521850b7752a04247cfe2cf6854c8}
\pessHexLine{599bf5b340c9151dd3fd777f4a2951f8f40a69485ec28c93414618f9acb656d3559a4d852b52f01c7ca6e3d311d1fd8f7f4f923d10661d0458c9d1adca16424f7e956673193ea667e3bb35b925ddee4b318826272457a836258f79655d21dda7de7e3163dfdd4c934a61104971617dffe33f468c350b94f621e7f277ff47d4088e86a45d913afd09fe203774b786062041afe9bab90beb5a6672154ed014554d}
\pessHexLine{b79de2f12349188d16c2a958f464e9e1f06768d4ceff6288a4e48fc5fd1ffebaf49996661eca743482e6850892b8e633a5352535b8ae2ba1f5f5b494e82d995d1294c6d2f62d915ccb10004cdfbd24cf9ec4e6ecff8ec55ec8d88535d713123b2a6b1739bbc77a28084a633d253bca9259636841a7bf24441b1843f57881ca6d793f941049cea38603c182901c0c2c7b6d8daceab0e642a02ae890cc74a47c6a}
\pessHexLine{65ee31fc32d4e1614d7b264a304b320c26eb65345f1669daf7519bb10fe4ae907528b71397c5e99953d2f9c21063b570c1a13e7d8c31816c8938418a13142b18e9c9d0c043023a07d98c3a94bbd63f86fff1e07667834e5b6c3f92c0034ea16abd2fe980ef5260c05f44f51f70ee7413cf23f57aa48720869e1942e748f214661b33b3ba18628acf20f354b998ec27a2522b59e4585e86dedfc0d93768c66fe8}
\pessHexLine{16a6b82de96642c95720dfd0fdf77f8c8f29dddefff0ed6adc73e079954ee24488ddc49be2061959300257c73729049916f938534cfff75f68356642547bffdd9ffba192447fdea0bf357d45352d524c861abd45332ecbf00772b68a395b40c936751d91c17db31af3c41bca11678b351839b770a713196fccf50165bea972afe695187788ac1a9d8338e6dfd82b763ad98c51d79816430fef910c2f5c9c1d64}
\pessHexLine{71b9f73663a6919d1e7abdb71abd6f186220fc843eec0a7dc819b839dea07e320c6058c7dfb99de56d4af08044384bb34e594450f738d900ec701c33e57c888e22c99d820dc43656a7d6ccdd999b537ed223b9eec23ea6d7f237120eb4e31209e0457a78a2e63bd3d4c8fc1d0479cf0d6e7263767eb4237a2b922d48a8420a0d97c735ee988165af5b662a784e9557ef24bd3f1bfae5bda165bb7abe69bba09f}
\pessHexLine{7f6764781981c2a260aad3436059aa2294af3a8e0104c87013af1ad070f19520fd9e782b00e2019e01b52d29de9fc4188899542573b4a70272f7baa924eed8785f497725bd6d1c6eca0ceae5ea9c23c22acd3997bc4b18541c1e88bc05caec28c5d41a0f530aca1522ca9e63aeee5e142294f99d6d4ce1db88f7a2bc04c77e4ff4adcfb57fcbb10f63f2c98be1a1e1873d858d177379a0cbca28d76447849d48}
\pessHexLine{9b95f3f33d0d38c24d3867a761fbfe87bf41e879760429f4be0af20c9b5909f36ba366d6559face4b4e17a64776a4fe83984b62cbd7d70e7ec59de4ad7c0b40dafa1fbf65b36b2f583fd5fff1c36cd29c553226fa1861bb79d293c3062425a445c6447438fd77b8d12754538f2e6e20e8c68d8be2d9ebc1862ebf89d8c7dba779656800580953290b61bf568235a3a96dc025ddb5bdbb30db4b0b41871cb0d34}
\pessHexLine{28ceba364583303826240274c6b73659bb786e5ff0cd60da8d1706c8f3df6e56f393a3b8c1115116d0575d434033bbc1bf9c9a9758bb38d40b39c5d800da5ceb4bfcc9e917bbfa5ea47d8051497844097fb6959c8b74b7ccdd5d9977ff62654ebaea2d4e8631b075136b720f8e624d85db1cc69a6f458db8f5702b265c053081e836d772bce8f08d2e561bc3226ef10fef3958d254eaee4a7b877981682a51ff}
\pessHexLine{0fa28e9d442ae10d866791555fd3bb747bba28d75d6bec1207d9c685784a77ca4436f280de02757bd033e3b8e31eb76b71d2861af80b6d62fa44419229d1f3432653321bef98337e95da88b7fa1efa634e77941e70197a3baf19dbcc3dee62879fd214fcff03dfebff03504b030414000000080000002100b5bde9a6f6060000b215000017000000416e616c797369732f515241434d4e6561722e6c65616ecd}
\pessHexLine{58cb8edc4414ddfb2b2a0b2477a7c733eec9048898454044422828249158a0c453edae1e5b71973de5f24c4608290284921d4242ac2258443cbe803dfc497f09e7def2abdd3d998960914899b6cb55f771eeb90f3b5d16b9b1e2b696d9799996c127daaa63651e2c6596ddcba4f652b7e1aeb44996ce8276e38342c5a9ccee543ab669aecbe05e7e16dc5732f3bcdd9d6be261a244ea6489cfefdffee8aed04a}
\pessHexLine{1a11cb5209a3e655ac4a617321c5329f57199e3c51e7e22cb589b009ed38a9526cf3d4d322d74a5b6812b36a7eac6cc0a2b3746171441525ef4ff53c2589f9826f2b5dc26635c77a51e1c4ceaea7e55295858c95b8f7f18307019bf4192cf2bcbc505a346e5b53c5b632aa59f81456d597f79459565692b39e5798f4545a45da72a396a224bca2795a5aa9a1e32b2d6e89d5773f7d2d7cc957af46c24f68313c}
\pessHexLine{10ab17af841e7902fffc841ecbc76ed19fd67b1ffb37c67a34c2dd7b63397804218762768ee3b3f328ceb535f29a48709bc853259233ecf37bbb4790fd81f02187ae6e1db2da223f8b321bf18f5ad8d537cf4422fcd9391e94a94d4f537b3ee2fb39623c5764ab39135f2eab8cce4cc4eafb1f5806161e0969a1b5d55fc6325364c37b8d0907622ca6ce237605d77a7c306add70b2cb243f5b3b74888d00ab35}
\pessHexLine{a2d32ae7f3477c4e3d95b175ce2876c6a4c7097bd3b39daff3a53a96e4863be2ebdc1200f9223a56808b1c8308fac192ceb556c78c0c9c1ae2320a80b82e6b4f112438bf4107935760a43e8e1650971bc2c385e42562eb87617dbd1bee394cf65b34203476d4b8f0c0611b603c0c43ded07fde01eba025dc283103431869693f92a5ede48b3074d8767b0004bbad73b38c74b51c3daac5350b7c1b3966fafbad}
\pessHexLine{2d7bdb6ce9c40262faddcab456d5fa5dade8b087d0256eedb76eedbdb95b1b81acab53646811597dd2e6754297fe4947d841064ff7aed749ecc279b22d9c379af88fb7867bac770f7a01e50c9b11b53ad52f07aa5f76aadd3947f9088e443101949cacb1ec42b388659d8af5e7d3bdabd3ac91210e2e0a478f0aafe5d986835b8daa255cce3a07e476b65d9c7c637195485d35f51a4faeccd4a22a138e634f89}
\pessHexLine{2b9dd33d715ddc18fbba96cda6c2be5dc1c01c22cde100f684211b4bd4302851935a521f3254d86dea5d2022f2726bc5e4f2bb51fb06b86fe6d84c65d0e91a473fc5beaa5be7d7355333dbcf3874b5f026ba1a8a390d16afeba2ff5b02caa2c8ced76ac2965cea8a41781331e8f75dd16f564de71df2127e064022eac80839bd5eead71245dd8e4510f4d364b0791d8c0b43c7cd8e811c866b9012af36ea4b47}
\pessHexLine{c1be6a6adfd3bd7efb6e5b370d883b3cc5812095cc26220665685cebcf8212c99983512906ce1dcc77ea2949cae79827ab127bc958ef08ad6b3a1137903fcf7e3b0ac48739064889f12dce9798fcb06d61f225cf84678ad859f23038570b5160b81dce6977522d3452f1475a03b30a1c4e4b1a676c6e3181caeb2168377ddc4e6f6b135dcb44bf9d03fd5aabf0eb81147ca5ba7511538926c3093c58ca27804a}
\pessHexLine{34c6f8835933123083348f3a601b20ddc8cc581206b941624a732e4a65ab0220a118c98505a4641e7296767a0e3bbaa3338d1e3777336ab13426556ef28e7363546cb52a4b5693a56ece87680fd3780adf9bb0e5ba36c205b519da39224d2d20f99151655e199ae7dfb6f8b0d80c8816447e06a30b4c1d06a7ba0840e2e03fd49cd5f3dfeb9ab14188c2a80224ff22374faec40bd616be3fd6d7a7efb6b5ec72}
\pessHexLine{2f78dca8ab6edf9dbaf6a2ba5c826353f67c571e366474f816c172cba8e20e2cc0a166e82e82aa28946907f9d52f7ff4bb07194bc64f5e8b198a1d6ae6ea973f5dbe308ca02adea54a7efd6b988f85d828342a12b9c36fae5c983861dc5b27f2c44b6489168677c8c6756481a3fd69ca6f8b62a9648977ca795b7b5cfabd39b93f206ab7b446541ba2d7c4be241e8fe9883fbd7579c9795386796d02b36b919b}
\pessHexLine{adde0e076bb437188ead5d4e7894b2ebb567e3c028983ac6dcb69d2178fb5d52193da2575c64eee868c2dc682a7059cd206696011a220abf4748ebb933fbe2efbfe87d380c39e78f983bea549976c8a04f225c5be983077f31199450fabee13d746c9da74cb7a3a6e21d89d415e9224fb52553cf9234765f58cafa4b0784f0e7183e49f34d3aa8c8e479c4d6546f693d5e3dff56644ee6846fea097222f6a0fd}
\pessHexLine{842a29fe921d59afaafaff4b6d66ddf42d8ac100d3844fa0642346e5922540f0cfcf83956e1c5f3d7f2610be09feac5efc2a2c1f3f9559b51d26c82fc53b70f4f0f59b2c6f82ac5691cf0e40d5280859556f61cae83981727de7e1b6e569db5ff29995f008151a035e82ff2713466a22225c4873cc2321cf99b84291e70725150e94e6a675d0f81631cbaf5687d6bbd67feb575b3b55b6a54fc1f8a641b163fd}
\pessHexLine{f6d4393f70767bdf72083528789e4241187cb0fc17504b03041400000008000000210012a5c518670800004a17000022000000416e616c797369732f515241434d4e656172436865636b65644c6966742e6c65616eb5584b8f1bc711bef357547c498f76343229e7c20505c8abc71a5cc9ebdd359c68b119f4904db2c579ed4c534b4611600446a05c0d043919be18c8e30fe49efc93fd25a9aaee79f0b58b18}
\pessHexLine{b0042e66aaabebf1557555f5e824cf0a034f5319af4a5d065f9d3d3d7af55ac9e2952ce7277a623a7a17c7b99ea66a7c5aa8895e7e9315f3dd5c24e7f9528d16466769a7f3e8e1afe0855263303305a36c911a7c2e59d2c39c454199c5ef54013a35d91a5756e8a946d90f753a56cbce588db2b12a02b8209e5896a51ec9186eb2028517124594322e215293ac5020d331c88941b92432c9c68b5816801be24e}
\pessHexLine{a18cd429d32b15c02a2096918acb001e3eeaa43251652e470a4e9f9f9f37ae1dcdd468aec68c5296ab149ea9b4549f6bf7f0349ea24c334b4ee40d1cafa2428f6b308085d4af9f2fc653656007682cf7a8f6f00b4463aa8a73532c466681be39c2a92a928591bc25cdd25196e4f81ac50a4a35626aa94c98e5ac3b91cb63546222254d09dddf7c4aff3a08ea04f1ce572024f4e105ba91c0ed9fbf87dbeffeea}
\pessHexLine{21e144970604933da633e1f6bb9fe0bf7f239e0ec01fe1f20a064f405c5ef95d8f09badfd725d162f4cf407f605548d0e52108d4a4fb28c2ebf74dd0f54dd03b78ec753a180e8c5bc2ac6199abd14e93040a5e370bcd44a500a2d6e105dd01666322731093450a7af0a4d6895e7cfcfb1a6f6ff0f80172c72a9d9ad94197ac8d5628113362c1282217dc6048d9b554c7e4985aca11e2f0e33f8a49ece3eff6c7}
\pessHexLine{7ff2f2284b4bd0b443cf908f0d231a872e2bf8fd3fffc6fc4f72b824237c3d0bba57157d3493e954ad9b77f0180d142d0bbd83ee21143770895b7b578790256a2a1bfcecd90af707750d2d415006139d9eb1668413c1b32270b58dd50e4e822e6941466e49c8d27805975686cf9bb2c98b3454d72146c412ac2b6125ec0a16a54ea7add0ef506773150f7a5a72d579ff16e6e81dfaf40184727ebe453fffc54f}
\pessHexLine{73cc95d252f114d864794bc9324043292f9725d95d0626634d942d0a97c492487697df7b50afd7e83748d7b6589b7fae41361e8d63787c3908d6241b838dd5deed5f7eea3d78db827e3dc93095d4d2803e7499566ff7adf620510945e3caf2ceb078c2886409b73e92c5388c55b848f53b52c8023084cc6056b9b21c13f6811d604536f45bda5cb82d924dc6523c0b35927896df2735727b53f64b5bc8441b40}
\pessHexLine{51a5aae794785498eee6e042c612019ada2c76894fb6c461dadb1a8705575125a82504d26409881c0b34d57e5af7a834beaf5bd59779d91f743ff0f6123140db7ce355757249f8377116b623490fb066d2fa6adfba71beb4ffedb34a58bd4bacbbaba08bbeecb07089356785bfae6f1ba51a9f61e72dc6eda50fcd29b0110cb385c1ee734f20c5929a8a704197b0f402bb6fc03ed4562e9be29d63f1ce83ae25}
\pessHexLine{543efb79d05ba7787cb4dd5990a52a11cfa668bb58d9aabd8e4d6578103471c989398b784ac01a8f51c2fade1fe487ed2cb74ef83ba5f93699c8c49024fa62a356048147657f13c489c6de7c3f842222be7efb70bc204a1b58ecb39f61717edc2726fcf3830776970349e6397a914dc25c9ad9210d5f4506fa7ef4108f68659f439caa425628ca5976035dac4aac1335d833eef9afa509fea08a0c8b0984fef6}
\pessHexLine{ceb5f5aa8bd64160d7760482e95cb57ecb556b03ddd6d9c15ad930ffee6e66b3c67c4299ba593c06098968f730ea6dcda663dab4f3105327dfb9425a0f1ae8383eae4292d83b503fbe17dd6342b4f34e169ac742ccacb4caadf7556ea5556e212ddacc37ccc121d2aa0934c1f1f9349669305445aa6288d0814e9cd1909a667612854fbebafdd3b79f50c20c836bb78805d4c8146769cc25b21745be566fe801}
\pessHexLine{79c865f46f18e459a98d7ea78254fd9a0cdf149c578205cfccafec4c6fef2301de257289b33109b4b3030dd75500232adb9bf2e25a1e49c6031974b7788a2d9e5e83a7181758ad1850066c4737798356924da4df363cac69f50c62ad3b63126cddb19ad2c23724eb5aed105681959bb8dcb0558d51c380ea8807649d5334aa87f068c76485e38710b52d4184b959d71244ce11b66e89814ab4812132b81b95c0}
\pessHexLine{6110df28140a775cdab976a3bd8c82de766349d65bca22adcab28869924af078a476ce10b185fce3b72f6f3f7e5ccb847354a14eb22cc7ba3b57e453cc3173a39b285a6fde41cf832ec6d377ddd3c6f265dd9058f005e641fcd41895e426286592c7789f24a140b238202feb098e223b64d06b21f56df008ef669cdd18cc7c51ce102a77238d584a15326e798bc193611023c0a75217b008baf8eb35ed8d467f}
\pessHexLine{d4d5ea3c0ef0aaf9340b16e76d3a05f46e2abb744746baf084ee3f068582bd4827593cae6fdb7bddaffbcffa9df942e26089a2e8ae809d492db13e9baa374d3a6b43261b6b39fcad9b37375eb7b8369ff8bb93b8cab621b9a27c9a43dcf6abf5ace406ddce49acf6105db76a00b55b9b0fc7bf449ada3eef7215f7e2093945d40a273bb09f544e7833d71d6efd0f043ef2d3ef85e876f9e9d1679f7a5444aeef}
\pessHexLine{9350df51a890cc290defe46f8f23cd894053777e430a90c7686cf728fa4e530faa732af8cee91d08fb97bba677b01dd789c276c3d38f077b745f2f78244208e65eebde4fd936778553fd9295994786e73b35b07dd86d793c2b7f9602e0cc3c768e54c3dfbd4854769dd5dc1b5fac6c3b08d170ae56cbc193f6f41ae1e818d95a8646ba96aecd6aebbdd2f3ec3e3d67b59e3d8797f50e512f9ecbff4bf5c95ed5}
\pessHexLine{aea13ddb964459878ac262123b64674a8eb12df4e1eb524e395f363a9ed8d778bdbdadd0197841e3a4951fdc609cf83460dd7187a035dbdbb1b1fa7e7497c64a46683f2289f6f7a208d7af2ae5472de59b56de63c7ceeb41c253aefd62545f102a656ff686a29a264eb662e180bf00d19e836d061cd52d26c9d20cc5874dd0c6ad3632bf3a04ea486c28228287284c27f8809c1d544bbf3bbe00ff0f504b0304}
\pessHexLine{140000000800000021001dc22d259b040000150b000020000000416e616c797369732f515241434d4e656172457865637574696f6e2e6c65616ead56cf6fdc4414befbaf781c2a6c701cb2c06521546948958a360de4d628b166edb7f6507bc63b33deecaa42e250a1f40812e284ca21123fc49d7bf94ff62fe1cd8c9ddd24db549150b4b13dfee6fdf8def7de98d78d54067604abe69aebe4eb6f76769f3c91}
\pessHexLine{795b31b537c3ac355c8a80af431d205341b0b9f11e3c44ccc1940899ac9bd6d083a0771b19d308b5b705cf710e463a54a3b0610af38d31cb8c543d24d0b29aa2022672a8f8d800371acc99841a996e090fba1d69a4c511cb9e5b6352f182534cc005b9a5ff39cf5027b0b1190856a36e588670b87774b40c7899936c50c09728343ee0ddcd4e55904953d68fd9195c3eec52525273bb091e098305aa23a3dacc}
\pessHexLine{504cfdc221aaba356c69b85bff0ae7fe596774c9e1012f9e36a818a5ad032185278c8d2a048d99db1ee43806cd0b41f017350c61f1f2e7ef206474f79002ad61f1c34f762d82e1363ce6da2472fc5040386e0570d8fec242f970f1f2228abc2da20567ef32e516c2ce2d8b920a45614a02fcd54187db0190132e76a5289477ec41a9f51f2546eed523cc732e8a2068149f3283b6dc52610d0a35cf5b7c4714e1}
\pessHexLine{c4bf8de0f8009fa192303921afe4577b30551fc2b5914694838786535691274698a4660d843e7f66117db2cf48e13089601b16e73f126b8bf373d031ed5d9a2dc8155f8112d9a33979506770ec3cc43e9e44b7754a7ee203661252bc4969c146ada969e0d8398fbdd9d8914686539ca474d9abd021d5b8f295ea7be5ee2cd9ca184bd2043e87c169ddb361851c3e6d9c76c3550209f1ef2f7075c53264abdcb4}
\pessHexLine{ba8470ed244814a96cb2423f84a3b94b95c1b15f3c81569306c00644127435b1da6c9c369b64eb6a55e226195cab5374533f1d33692695a23ef91f190a07d42bbf469b1fc3e2d5054d988c268886b02f0523bccb8434f23bfdbe87d93c86377f87b379b2b578f51b5d06ee55af3abb7e6fb2bdf238b847f2a1d8bcbb1b869333e4454945d0b246c25b557e7429b7924d11f6ede3fa7a78ced38a947597ba58d5}
\pessHexLine{213533c2e2f51ff7d318eea78bd77fd2ea9b7f9cc2bb28632b85b423e5e433c0194d6cd84fb608c99aa69a430768dcf990767ffbc9c03ae0c210f5e440c786acdb3b81314ebca7a57fab8ed2aa831e3b915a45a45c7c6b672211904219c57d888e92b2a452ded2eb435bfee1b2cf9748731db9ec705fa17e56d90a51798c6282048193fe6ef5bd89123dafeba8eb7706521029c7d664421e53c1cc2ecd849efb}
\pessHexLine{cccece1d55400fa03c8260ca147747c00b7143d56245d58d9235a7237548679fa1bdecc32da765112d4d84a5b5b1f5a953b3a04df624b654e5a41026e83c0cbddeb4159c325e2c228a4efd16d70e17d169f8c907a23f406ccf0fdf3e4ac48d51222e4749454bcda57aed019c341513c45d9f0cc56b43f4d847e4a7ebd826a12f866462f79244fc933f86a798087cdf6bc18faabea79aa4cfaddfedafbe81dd14}
\pessHexLine{6aadcefcaafdc638645c419b6cd16f40d9f6e3a61f33b78e084bcb8d3cee3427ae4c899519b1def2ed83e28e4cdf9568df7416747d14df463a6d24c96bf7b524d572bc5082eb474be9460ba16e992ea59b2ed0edb0459dcda190d4c497a5255e79ee2876d4bab774ef2e83204091dbdf5b3f0dff03504b030414000000080000002100286c869d85060000321000001f000000416e616c797369732f51524143}
\pessHexLine{4d4e6561724d61736b4c6966742e6c65616ea557cd6edb4610bef329a6a79031c3546c4f366420491db8b093b84ee01e0c4158894b711d72c9ec2e653969801e82c2b9162d7a2ad24381b64fd07bfb267a92ceecf247b2e524451208b677e7f79b996f47a2a84a65e09e64f985163afa5a1a3ee3ea69c1f2fc2867d2135704be39bef7e0d1de824f6b234a79bf4e66dc78dedd3b9fc1839c692da62c0721abda}
\pessHexLine{c0b49473ae344a415a2a301907c999ba33514c4e3348f8b44cb88ae0195e98f3120ace74ad78e2696e34da1046b05cbc7497f7cb32e74c02538a5d68409b95e2a958a09752254232c3b533c517421b2167deb4ac3199049e7325794efe25f042a0ed528919aa50a0095f408e0a4e59283c325ca16dc3283f60da4b29140e362a5df1a94805d7361d94aad17602e7c248aed1c69dbb9e6405d7159b7238da7bfa}
\pessHexLine{d4e1f518f37ec4f4f343911aafac3090fd8b8912498723ace24e52df96ea397cc5a5e6f78574bfdccb6718b8c98a4376eec9524ecb026166939c629b921567baab83e7253c853467330daf0ad886e59b9f5fe38f43cc17fc8768b70860f9c38f7082ea5821c2180af8f71712f400be83d3110c77c177f791e2558e76118b0252966b1e165b83c00a8aeded8526d99c1b30b03d6cdc2ef40ef8261a44881e8868}
\pessHexLine{8e981b55f3d044f156b1f545e0798863a978e1e4c784ef4aac3e1a5d8f37806d7408e02f2fbf3fc33b7b1afaadb7201a9c9e919bd190fc60763fc1d9f2f2126f6079f907ac08c6439f22b8bdd051cee5cc6418d080229f5ca007ec8cda628ab254decca629454e496a1c0a38b5a646f61c5b1d3b964445860236423ac3180839fbf73f7f536fa912ceec9f807ec653a6b19532cc430cdb6394d3f504333edbb9}
\pessHexLine{eaa8b9ced89c5380a446b92edffe6673b6b0d7d8e4c3ddcce215f185011e349ab06a2e44fdf0318ff4455140168a2c1ac0d9a80d749a3139e36b6851b91ac4fc1eb24140a8350ed4399ca2a178b4038a06d0b6df44988255ab35d5ae6cd4117d51db86d19129a9de7d633803d73a63a3151b88e639f62b4ea54f6088b64986bb7e138bed128bdc28186ad717fd55bc7cfbbbcbb358eb088bfa7e17a90ba80bf7}
\pessHexLine{6abd1144025fd888acea09a9fafb88b30822831ca89bf8a38217e3cecc7b1a27133b68944d0d9c4458487f453d1539d2169d66683dbe496f938682e5bb3f572e6a29e6300e4fec552696effe72e9d4322df3a429c78e2df67e14878da6eb87260dd747334c64a65ad76db453a69271ce9d1bdd2031e62fac80b9a8b893486d493d6fce94b01487a5976df15fb1a6a8d2d2973b9bb485eecffc033cbbfaa24507}
\pessHexLine{ee3d98000b5c8bd23b845473ada18809af372ae6462457dbc6705db38806cde97ced346e4e2b3a3d880a7c011ea0af48615ffa7b2f6a31474e4d7318074daf0e77ebbe35bbb3797f8606fd2a1a84350ee41c3f157ee2268d9463160d4676a2e2dbbe2fa991e596a4498d3fc7df065ff6a34589bb3efec8ec7d2cc436143821b22362dfc277000b9c2afc6f4aa714ae9dc7dd79303c88727ce08e183eb6081cc1}
\pessHexLine{e446b097a711a46c64377c1de2378c341aea877ab51637cac76bf27642f7ae9489cd14477abe52a91ae6adc2b32b0ae7f468df2c7ed8378743ddf58dbd3bbe7e17b777f43eac3012f1535f560751336c9b68c8b9be85363a62ac87043c2a1e46839ea08ed764e6432a0cca1c3732f6f128657e01a787b7c2e35b619f278efd5e31e109ee61b396102811ba1b0133b0672db0aa42ed235526f430b51c656972c7}
\pessHexLine{8570440e1b03783e16694a9cb647a4e9f56f186be2a08e0989701a0a6d3aaf0ee723a835060347ffcb4bfc095e565ecdd59e8cb7d65a0eff7c3f0f60bb90144dc0d8c6d2d02e8ec30e94059f3137ecb4c862b99e547647f13f3cba448afdbae96f5294d7146510b8fd0ed74d4e9b4f672162a62c908b7061c775d4de07b42ebe9ab6dbe7934a6f0f07afadbac6c861d1ee87960edb69ef9613f7ef2607be3541}
\pessHexLine{dcb7ca31d53ab5049b42408a0c699d17b8a81fe3770e95b8c3d73d0f1298e3b236f4adc532e147c3ba99126d712c9339a3c32e8b05cd8523f66ab8bbc28498097e62b70a59ca73bbe16265f96c6ae0ded375a0dae8a3a8c7bbea5655d7c71455b8512d74f9da992555c7dd8e870ed04ece912c4757f04ae99bd427a14593a1bbf7ca42b7e9db65f4d07aea4045f8e86dd85ebef9350067a281cc11cc461b653a}
\pessHexLine{ae98c9769a9548bc07e09e11cf31b8c1fa5bb4611e49dcd504172994b0bf8f8b32a1f5dec079f89899e8255725ae3db8585d9758bd77b9056eeb5a29641f5466f7c8eb058a3f1448f6c1403272eb7199d0e7a6afafff01504b030414000000080000002100515665e1ca0700003019000023000000416e616c797369732f515241434d4e6561724f726967696e616c576f726b2e6c65616ecd59516fdb46127e}
\pessHexLine{d7af987b3894945826b25314554f39383ec729ecc48e9dfa800631b1225712217297592e6dab4680035a14691f0b147d2a521405da02f72beefe897ec9cd2cb91425cb96d136b82476482e676767be9df9669689d34c2a0d5b8225d33ccefda7475bdb8f9f70a6b6c73c9cf0683f1eea56ebcefb7f8167630e025f402c341f710503c5443886a19229c43a07a9e2518c7ae09cc7a3b1ce3d940c93228ac50872}
\pessHexLine{ae8b0c98882065f90412d48ac33ebc7fa72558caf38c851c0e778e8fe7061c54eafe29d5a425332ee0d174a0e268e78287858ea5807f7091f3077175b3958cd0023d4ef7d939d40fdb121dcc6323ff4969f8b15645a80bc5edc0215769a119c9940b55e37b7c0ac69c7ac9074534e2ba25a408512fce19241c7d0bcd54f4319099592965178fd0053de00c81e9de357f5a4c6b150f0acde1792243042a568a47}
\pessHexLine{4518a39617503bee6709138d47835dab95a9f88ce1dc880f61cc92339ec3650a027a30fbf2bb5770c9f0ee21822160f6d5b7d5d8a01a4be763ce1e8e592452962487b89abfc795e0090c80b9d0ebb7a05cfeb18c8a84a943c587f1859f299e31446dcf7f09ce7e9c6b1fb100a736b446c9cfe391e0110c5cb7d522734705cff3b76b6f42a6249ea247702a7cf65cbf8bef9ca633c7083cdf9732f35336e138c7}
\pessHexLine{4fb818e97147d99b0d17ba34d1989eb3344b30d8df8ee9ce6ea973eec42738f0847fc6953438a333b337bfeef9650c9f715ff0f7666f7e5be3b0f1f799d42cd9d29aa799f6ad1b0928a377b7d53a632a36f17b593be65c710c4d1c6738a84919b04ef76f1ba78206694ef783d9d73f0b77aec931fcd083088303b901072a2a00274796c190409f857b4af39c8ddeeccb9fdd53e75e5b609c540921aa8998619f}
\pessHexLine{130635188eb3941f0cd03034839674fd099ffa2fdd0aaef5a2cb70ce3d8814b28781c34030271be7a04c6de7330ca4db99e3daf85705c1b54217629dd33e1acc5df8eff7b038e296bbebac62659fb43a69af7fb32929ee16ebf529d806eb64abdd7261ad774038b9bee29aa1a1ce12592dcabb86393872fff317189c9761c2f23cc6ed3ec8f2058b56ccf5ca157874c443a9a2b5f2af5a2d3de652f194400f64}
\pessHexLine{a191a5314fca4d7dfd2fd89dbd7e6de968ad971e9a0b554cecba7ea9ad6f73693d48bbb87da50adaabe6fb0abf4ae30a0abd3201e360304565ea1c9ee34b6f2e5aa15b39db78516267c7af8ba11aa4ff6728ad11436606dc430a1f354ce67b8c31a1b0fabe031b4c6cf6837b6713992d2fc210d75fb3e968ec2f662a18b32fa61efce7dfcec5d4efcebefe112f1b2470a565f1cf585270d44a82fd9bde621543}
\pessHexLine{02ab56b8d9946ab388a4538e73ddfedde570b34112d47f693b3e067ec110fe15f16b77c6f74b0a94675c8d3943e614f392071b6da7fb515b74363e743bce26de74f15afe8b65a1b3e9766ad58fb16f34213be4581ee621806535c8981e23de1a06d487ced99b9629b7e7d1ef8f8e87a4d386087231e274c832aeaa7e82d20fbba37dd33bc06dca828994b6e3dc5af6d471badd32beeedd7529fb8c497fcc0ad7}
\pessHexLine{866ee9dfea00b1e1837b53ea3c369d5dd91052634e04a2638c9a3f07954e1d260211da58f2be2dee7c80fe5ba3561bf4b230e8fc2910d5593066671c76e8f15a161d9a05df710ead32e411ba14e5719a8114c91498861debe4830527cb121b0c6481d5bba9ce8a1fd5e24b6724db1aeca09f53a8faad584fdd35cd821137ac12a4320a42966bb269a1e15a31cdc4077595964f7a94fb66d4ad9ae502b57c9ab3}
\pessHexLine{112793df721352a1f3ec5a746c477474059ee25a040aff1c037c8da794184f98f6a97b0eb0a10ddc1bf42dfb75b36a9665182ca914121dc302c003aac595ab2fcb18a16e75310a03c5735928ac884bf1d8b553438916e1c4b448d0e2802e7218e00940f0110e0cb5556e1c23fbab97f0b639c9b86d6c94821364dd1aa2d5dc446e1c7196f8284fbea84c9e1bfc855469208ad45dde6fbb40c6a6376340165c05}
\pessHexLine{a0c197b5aa54acd886ab6460c5f3224d8d6f75216ede5ae2bf96cf4cb1be8dccbdb59aae2ff72e613ef7b5e46528c4502651dd5a7c0cd8be8c18fa9515f9b80c74a436135eb36f7e6af86b586b455a5828aec67f67710c1fdf11641a29ba0091bb0c03b94d4c180b461fc64ae67f4ee078187b1ebd7e31efaaca542102e9c11fca21fa42507edc58958b6565b9452b569fd86f214a9518e9c5d78a89fc167950}
\pessHexLine{7ef3c30377acf9d6802731138732990a99c6ac71d6e0e28c27289ac3e5aa46f31538d842f7e00179c423d0f49564d018a029b6e79abdfe0239f4e9a206af167d667a7ffbf4d43c51f72a60e2c1c4403aefed37dbeb5870021d68240fcec71544e300527d31bab1979a98794f6df2e14c3930157ef6e657fc09bdc8db9ebdf9cdc37bee0dbd87788f3f7501bca23bab21ce01811b0f6c7e1e36307386057d8cea}
\pessHexLine{df87b06dce05a791fdc8430bd2dba07fbfac44e56731db95ac50c12b1543ab82ecbc4ec509c9d8cf426598da57fb0dedabb392102201e4f0bfd219c739c10c6e9f744e28dd37eee25df79ed576d0d0566fd2b202e49e137b48324a9c938a394873679f0e6a882c960874cb38dcbf8ffc3407add1587bd5fb1a0e6fbed466fbb073e01d797f0f4a2862a195a4b083f1c41a3c4683279d2e4561a75b31b125def2}
\pessHexLine{38883650a1625144b58c2eaa3c5fd268a3c299ba1620dd6ec3c4b5e97a8d0c0d6331a5e1f282c36388e81b1b04d531fee1ef553344f2447f5bd891d1ef4dff11f13f504b030414000000080000002100988573bf82140000284c00001d000000416e616c797369732f515241434d506164646564447261772e6c65616eed3c4b8f1bc97977fe8a8a2fea1e511c0d2daf134974309a59c70bae56b44681061146}
\pessHexLine{8d1eb2385da36677abbb49ce503060d88661df9240494ec6e6b040bc80efc941a7cd7d7ec4fc927c8faaeeea0729cece661307591b229b5df5d557dffb51356a96c4692ef6233fbccc54d6fbf9f3fd83a787a9bf7c92fad138905947f1889fa92c8f5335f6c3de1395e6c1c4bffc999f059dceeebdbf102f0229f2652c68b698c07471aae78b699c0a5f4cd5859c88c49f4ce023f44f6528b2c41fcb1eceede0}
\pessHexLine{ef2a3a13f09189789e8fe319cc5caa3c8007fc8c6496c9ac2b925466325de0d81cd624a8f7125fa51d3f3d9bcf649417b37c11c64b998ad3781e4d441c09e98f03e18ff3b91f029c78321fe762061fe13ceb897bbb9dc88745112731faf4e88829312284911e9d4e9cc8486463f8988827eaec5922531f4892f18b431965f289d25ff6c33320561ecc3e0752547f39f26749881b38927e3a0e3ebd90e379ae00}
\pessHexLine{bf82f40c901eff268e2707a19f65e2e7733fcae7b3bf8d1410747614870bd8db288d4ffd5315026fd4f8208ef2340e3b9d288e8080c93cf74f4329323946f09d4e477f134f632454d6e92cfc54d19877575f8b87e2c565227f215efd5445397c13575f9f88778762086fae7ff34ff0e20bf977328dc5f0a49ce824f016f778f5b52b9c851f66f0fc53a482b8feed3fe23cf899d9fd10c6981fe91387390f7686}
\pessHexLine{ae6bc17b2365520e852199cc854310615c278c41004514e73eede407e73120fb0331f8894061d41beba10868427d4e6b3b2f1e0ecae544d28093c910882327046ae4036b8d90f754845c25bc9ce93c124ba170106f6aa937ad10b924550b3f972899712a67209d6906c8a732f75504420374fcdd2f85ea0a67efe1f56ffee0eef6c5f5efbf12496f860cd6c001b48271bfe3159780edc38e80ff9c439ee3ec7d}
\pessHexLine{027ba0890eeddeedc98b049067002b0410a83cd3b4ebcd23b5108ed99f5821c08138bd04a0e952bce2b91ece38819f802a635ace1303c0e21f84a70c434bb4350a044664601f1e8914045acf43ccbc620dfccf4f92f0d2e093cd675e283df8d06f154a2decd9d3cf81bf90224000553e10c13d26558d9deb68a7210aeb7d936d3c02b7014602f034f2df1bfbe9c49baaa8fb859fc343967bb379583ec453f87a}
\pessHexLine{22fc5c041a06d2330be2a5c50946c7a23e90b5fe96905df5f6e0e1df347ef864301cac7a7db724a610305d5ee462f588917ed522ae27dde0a4424e9041a4e8442d90f8f8114f3db013913cf3527516d862aa406581b1499ca95c2d547e0912701fb8fa60c7199200189a15c26204c6d9db7da045e4412921856cd4e4c3d9840dcc8b407dbd683e83e58de43d80c97bbbfd92b1e263a8babd1c1c514614686a28}
\pessHexLine{7a0e6f9e00fd84a3c4b911f542e7b48295fad9ca5462dc7983d3a4a27b0d7a54b5ccd6e3da322fd2b9dc28134d1d4308de2c8ee28a6ead44b0d23fc80b7080e2facb3fe64009e5875d47abe54cce40d6c35ca63d90a90016737bfdeb2fbf2e8c4155a551d4d7aaa7d647cf6cc2dda47f27b602be02574264e8e217f0f5802692931eb5a91ac751965774f2640d63276a3a9529c604ce0139b13fb0e03801f80a}
\pessHexLine{638dc57957302ed7bfff57fa724eaea76195eb980faa3f9cbbccf183dda15ea522504e104978aaadf4dd09dac1ae96f8d7fd8251a4fa43500ed4a0fbf4f6f1502b25090288cac4432a0a76ed3d1c3b343383e43eaa53bb8fda821ab0104fd3aa4d169e201fdcd77a7a6039115fcc330c8b1c6d128079d7bffa25e1efa24c3a808f56666620d217a84ae6683b8d6a51a4fa4fc092ef58e598968a2cde2665ab0c}
\pessHexLine{3fdf38bc5f0e2f143a50c6d29df7b2cbd9ac1b285b7dbf05036b466b5bb5df12fa36bef9e496ced99608d4cb72479b5c4f45b86afec5ed347cdd8e63e95ec3e755e2211141e0ef6316a07783eb6be5009d70b2b7e6c9b8af16d306517c0c094d61d200e103a34ef8708801fb109e0eb51d4a65227345712ed801f916f29f1198c78c8c112dc3143ad47b280cd87fb799ac19bf4618eb6c8e6391daccdabb7de0}
\pessHexLine{82099087b6091c63ee84496b33dcf532a0442a514842888e40bb66f52000e90ba0b4399f0a3538473644855b1f0a196652dc77c55d1e00c4392703c2bb1f684aad9d64898e318e31388a3a1eedf6cc589cedbd046d9260174acdf6666c24a8ee462cd9b786676b71ba09367bbbc31683ea584159c2746411a2381990d7215d651210cdd33a6dbe825e6342b9d9d7193354e8a50ee0d95b0292c32a0dd8a49c5e}
\pessHexLine{222499619a8242413f7ef3efda8dbd422a4300aefd599019af05c8f99349c3e00463d70028012f8a6041cb9046b4be4a3758dc78a18d506a9153930307a234900b23b464553c12af877a0d07d3472b7bc4c7f3f2f1c6daa2c10eda4d58459450d3af7ffbf7c2380bcc39b1e2e3515d83645515a888fffc17fda5d428c0edbcb707e8c147dfc2107e1c986ffd3578c24e796993edb2eb66c9e128b7dc40172555}
\pessHexLine{be45e7e5a9687162e88994c41c19f56c331d8d4a436669086f0ce1dd3594ba5b98fa36dfd5a9795c92106b3b2859138591f969b764bbbdbde69e847188b5386dbbad19132c9a3504cd4cce35d6bc3de7b7685755117914298da1b41d2b9404b49de246c2196b04c461ed138efd1d3e53390d8567c53d1b6210cb653b454ca343832124b50d806d651736d593327dae6eae445ad463ee8f194d083f694c256c67}
\pessHexLine{c3393486f3b025cb80d86443f1a0400c7c69c599839b6c73ef6d8585fac4ad0059d5045d2dc1df517c812cf8d130a493f6b24309da0289c6087d12c6a768199278e9e5cb982b47a935d0f8a00a553c7baf9ddd7bf740ca4d251dc97ea616e02eb0169ef93309bc90d379c8610f16b9b93a0c08fa3cc8145a3bbaf00d867dd913cf50d1f975a84c79dec7a7b9d415731880661fd78a413cc792d6553955ce4d68}
\pessHexLine{7a1623a769ed9b84a7b72a8ffe79c4b87bbbcedefdfe831d8a55dd4d396a51e7fd61bfa8f3da612f653e9c1cb446b918cb1ee39bedaac17ac6d58722daad559af58023eb7d33ded68390ff95a5af3e68261e8bd5ed0b1287d59987ed339d8aa9e290082341903c03e8ea0343baff18f74d4026ecbaae3e9c3caa86bc3461267d142c18dd5277676a53adbf192d19e9369074f6f6707dd603a412af85ce6d8e8c}
\pessHexLine{95d6f35ac3b103dc9bed3350a8cd82e35025cde58e2b1b290b6df08298789759d70ca9aa70b818271c1cacb3f579348dc389a8d6ef36810043c63375f85f7d5b5456b8aeb26cc6df968c2ded405cbcc29d401cfea86a59cbd857bfb7ea4e64e873ef0ca4c53504b4ec53b1d47ac2b134590bea84e92df280c8f4baaf39bb5335017a3a9b257412800f7f4c73e394ad42448957bf9a10394e133bc87551051847}
\pessHexLine{5312773678385364b0312cca78ae5b10e74ce2c608f5c12d8d58d9d8a08789c5c3ab0fdde3934286287987f81261748d61032c25648d60de7820a07f968a3d3bf634f207381771f62988111982b6f8a26907c8b1d89c1c54238c5d34f22d16c5c28040b0f3cfde760aa9d7c1a0158055a38bc796fbe0ea9f9e6831112633fb1004ee0ceba6f5a61ec36962bda672c5c35b85d55d1b25a1c892ccaf2b9e79551a}
\pessHexLine{1d19127524085dd19e2e1ad6c559846ac7fa58ecb777ad8b8763ebfb3e32fdd5e7a0327efa2c9dc894de1ecab19a20c44fdfc208f1ea0b08d56609d0fcd87e8037efdafae09d78a6f275cb3517b381aba851d923639acec1ea257e9a4712c217e78d44f61febc6f9572e863a3edaa27dfae95942043a66d2be3b34383ac402d665bb217fecf2abcf22cab3e61111b8078f486a90707c69622a9cbd7620bdd523}
\pessHexLine{396c2ce2375a1b63285e5f51028d1b61ac205ea207fdd68470478c68a5df4f2fc6f142a6657c08c1df5117b3e25f0bbf2b881afe20039929c07309bf7544b1a609cc70d04b6b654dd07d4ce3e1d50cf9f3d0909969bedfd596f62599b1c1117dd09a149b8f0cf37097b4fa4b0d674db8f619be79a7c4eeae8e6d8f7ea1dfe8130498227f46ea561043f580e8f02fc4f8894c41b77a7bbd7110c799d4538d05df}
\pessHexLine{6a6ebf9ccbfe6a5a4ee42d388c8ac206b64d6c04b52d665e062ebd74898d2534cad61a9a5ddb2cd26f5b64aada859737537a1e7306e15cf7f2b9ab72343fa5f2113aa5426bb484f41041f03af08303d4522e355d8afe94b8fee7ff402a422a503acb6c0d362626bc093a8572b6e193adc1272bf021e142eadb5664dfc4ee74c0853960d86ef6a00aacdb096b4078f0bf00c1000b1a280606859738dc4a4d7a6a}
\pessHexLine{e643f035d5af496b9cd85240972c1f4c5253cc6bc826fc1a6d0e16e763aec86972c2eb52aa0557e70e8ce6e11b35c6ed4c65fa19985d7030a5f4cf2cd1641ca65a2ab58436eae7052ae788caf960ca63aebffca3eaa6d3d074e226565d0d019741cd44e512831a769d2aef96842e3742b28d73523905d782e05f76114ef7af3dfe3f2f04212ec2d484a5561911165d7409d72b99d9b5872223ba953edb38264c}
\pessHexLine{012c4b662c02f8e70efc7b074222da437c8ad1286fd8d35bb6988b2d4c42813ab9542a8ac1d2bd14d3349e011cb706e47c5b20776c2877dc32489c75831985591a41d6210a0bf7d333609203ea28dfbaf57ddd78377a4ad1882ded62d7325f5d34125d07440b04492b233cb3e76403d7dbab3dd3f98b7567edda0383e7325393b9e41374bab0cd4d4ff25c8d98618bb3799d899c822b4b723bbc5877d26f7dd4}
\pessHexLine{b1a445dc86936ff58a4c4cdb307011bdb04e1ddd61283cbcd9b8b3ec36dac8adf1c1b78350c62cb5d0af11766e1d5896e124c68426164411bb3dd1957500a56000bb18d01b826f6f9df7cd158612e812c0bd2f9b3ab724f96d88de2a2b9c42e05e4e6c6541e89f921859c2fd55ab1a9084a72059ce0b311257efc57326b9abf5cd0485ce31aad4b1abebfde8a19e6aab50d84a710c6fd00dd1c453154df04b22}
\pessHexLine{4ced90dd804ac1ee3e8b5e10aa1c0c17e82e5dcc0671c0819fc0024e053c78c021a0686263b38073a3e3afaea8b59075beb19fe728962546863d2b57bc208b9be6784019117bee026e482da09f115aa0a197d171eb06259d0b36574440dd508f4cdef0cd9fe035f5dbe0a35fa40bf8db407fe9970761915349115c1b144b029aa5ddde52f2890e12a38b4bf4e0f70b19e2fc59b3cacbe6091d73c7b8a5ac63ac}
\pessHexLine{08a99585d34aa38487706cd7511cf861d3c50cd4c430a8327a895981c2a36005011b2a7b8c5922260f4a670e2b3af514b8edcbb0d46bf677abfcb396f5daf8e63181829576ea8cb26647f3c0091665803ee3b184c4ff63e6a8a3db49b7c83ebff7cc734daba221c2c1882a3123a37b4865fca92ccdc0cc51adc9219cabf748b3abf7f0d8dfb975d7633b93fdbfbe2fa2577981059c1da454d588221133b0ef18}
\pessHexLine{c93cb8ff579fec8c5ef777aa4360ce8b1d343f0ce9096eb06a2a4d2b72b4f3bc36b7402004817acac5fd1b9a505da0ee5887d8b8f439f3d337727200c2a1abfa3efd5c31a7c2777b2a3b82c55c5d0545ba8c9a581a9bf7235d4ffd717f67c4838d42fecfba00a7ce36f2086b2b1d5442c4b737bbadb1c9d752fef5d4f4731a633c7863468daafda3517bff2818ddaa53a59b6583d65b24ce76faeb7ee4a609af}
\pessHexLine{82b22b9c5533d62f4fae891b0aa3869cc4c93cf4d375c007adf5fd2353d7d740c6f33c9e4e4b54fa3bcec89c9e78ba3bb45b866bd73188f02932daf00a1663d0864da17a23c34beb96c088102259630b65c098eecac6d362768f854d7cadbf6275b92bed38cfeec569eb5e6bca156594a95c7a80d119da370bd1d28cf0161ff396cd713987b4bfac3d7ca405e09415760657e96d92bef0efae6e14544e65609d}
\pessHexLine{5ef370672b1c1b87323c6dd59ef2e12c6e20f4f220956046c209214c8da5506a6186f93ace796430c71715bc5dbdae69631913de691e9aa86f7eaa242c8b3f16a51eeeba95f7340afb6aedb86cec95151f484ac9a7b64859dbecbbdb53b079e6b97a7ff0b93ce7b60837e5e45b3cbdd4ad9d39b30e699ddce016d6aab88555b65851374b3d7cfce827d63b3c36dad4ca9626ecaa1b8cbbd85a0df16c363558c7}
\pessHexLine{271b86f230d38bdd38f4db43ed324f384b30ddcdd549c96488e15592d25541dbba902dd3dad810fb7aeb771c47b98ae67ccfb0ddd03944639293955b9e9fd43eff879f54fdfdad72b5ba189b7a7aa552809715b8cf62e3d39eb8af3ede7c690e6d26f4d5a25bfca61bc866c9cdba03a1ec336e99a4387a3570203beb36af6ed032a3349e50e93c9d862290541eafdca120285899738adacbc7036d25e8f206aa}
\pessHexLine{ea9b5ae5505766036a53075375a137d4d2e56be3a1b58849998ab4881335cd146292e663fd88f6d57b6dd63e7960fc3437ad0811dbd6930b07b166c75eccf8c85589663404c94efb9d89ea213f1d38ac7119652c8123f07e4c8b71a72a2f8e39b1f2ee7a22cc4ae3a9c83ba54bbc4d3aebde1c3208f406d56448599f11b0110797d55345021217a0b04e5120f7c04b39bac18ff1b859b871a5d6f911e8b3be36}
\pessHexLine{b2ce82681a94235b5cd186b63b4754d6fdc9b2edce801a278ed4541b1fee9fe0c2c51585faed1ff43376f0ae8fe9c09e21cccfe3d4985ffbfc45ed6447ddb9e8b5d1b3b0c50e56271fb94b6c6fa4e5f2d58665ea07e0d9c3827bc0fe0ba8a534c7812a76dbbaced53e730a76a1986aa4cedce5b965750d0f7d3e89f340ff7585e20f2b40682a1b7f5a81effcd3a94eeb602615e6fe0f5770e037cf3f4ba5cc4a}
\pessHexLine{48f624d43c7606b4f7afbe75e507bec20b3a39f8febb280391d57aaa3283f745b75955f9e64fc64b372bc517263578f0fdd695febf3cf4e7521edaba5a5e98d9f5b5167c33a771455fa3e4ee77d4d4c03516f61ab7aa6bddc6f41639226cb9a0e7bc4a5dd3e9998bc59aeb337a68d72f4292998751f049255b30776d743762eaab709e4a74f17c0003e0176716e96e98c160f17de3a38f406884c6811f9d49ed}
\pessHexLine{a95bb1e8587e78e6475876387cdd178f8553ef7870c4b733e4a6045f8332b5020e44a9a752feb6068238e4108e5603ab5b06c50cc1826530ae7768687e3de4839fcab50bc36de7527816fa619b36eeedfe65db4dc74d873eddfa95f03205459bb5a176d9b84b521c7dc872732088f76f6e8ccf5d8be6211d546bfc1da85ed93ca0ba19939e0d3f928fbc84090d4a7f5c92279477d6f520cc5feba8f6222a146b}
\pessHexLine{1cf2f721222e8360764f4358c4b52e419a643f275970edc4be6c8b0c6e78fbc9ae08d34d28d8984566a7d22e6b5ade76c7ba31c5a3b2621193402ca2430e8c2f30aa58576de42cc5a428c697157f1165c1c76d8bc3b5f0403fb4fef5abff02504b03041400000008000000210012e9d0c866060000b90f000028000000416e616c797369732f515241434d506879736963616c416d706c696669636174696f6e}
\pessHexLine{2e6c65616ea557cd6e1c4510beef531439cd90f5128c90502423d98ead204170622b385866d43b53bbd3f64cf76c4fcf7a37808400a1700324ce70e0004fc09d47d927a1aa7b7eb3b614842dcbd3d55d7f5f7ddd5d2df3421b0bfb4a64eb529693a7cff60f3f3949e93b16d989c1421861a556a3d13b3b6fc17e5e647246532c821b6953b0294251af875926e640332c54b4688970a5a5b2505a6171023bef8c}
\pessHexLine{94c8b12c448c7072747a5afb737e3019e902153cad84b2553ef4550b7b1135a2c30c853a9426aea46d75d53cc35a3634ca13472ad68954f381f0336dae7d5c8d2b9124981cad30aefaee4e7565e2a1edcfa44af4cda1280a4c4ee452db81e4b1c896580e4467629a91e811aa12f7b3b93604647e260af4f64ee8cbf8f5a7284c9c36d9f526ce647c8db6ec8b9e61ac9768d67dd991116565b02f7a2e32995035}
\pessHexLine{922d6775a475a28f452272619291d284575e5496a3861263c787126da40b874c2e568f294e3b454111edbeff807f5e5b40c13dc282f8f201cf8d0a23971403649a692315f14311f4222f4e992907d23ec71802050f61f3fdaf21fd3b261aad0b84a09e5324dc1b41239fe8d9d1a2924b084800c1ee172a0c61f3db9f7e35cd92785c0face6c1ac5210c1de876066d960b0f9ed2f66fb0eec3b3eef18e22b274d}
\pessHexLine{84c17c8a89a30e21925796d0729b001dee46572a99c0a7952d6582bc094632177384a96e378a28716796496601488b8641102a71b306671939eacf50e95ea2d16ee7d0126d3067906863ac23170c7c790e2f089e33c2e06bb868503abfecbe5f5c4280b4e41c363ffc022f4208521e1e57ca5572f291bae2f468af6248800204a5e338ad71c580735221265cb7360eb4ce48d66efb8714422bf726c4dc205bd8}
\pessHexLine{bcfa0656e3ee84a0485621ec81b3475fc1555b62a768a81081cbccfb26c2b960c2cec415a90f5604ac54c7ecec5e313760ba268b71264aa746df44f2caa54c26b86c24facac15b17de8dcb2a8e695ea624f411ddc0053918f39f4c2f9d2c430b4bf6b1e5b99d2e799a4a40db605229b99c782a60bb60c60b98776b764f1bc0dc9a38ac4378db13e79878d347b2bf7819c2da994e0515525370c08741268a3be0}
\pessHexLine{0cdec02415cad9e49fc65a1d554fdd25beec206fa3b0da3a726c5efd4c496e5ebd82724c6953be5ee4077d35003a1fb375835b59e551594de9d36d6b2fe261c4884214b66a44752ae39af670dad9f25054b6a321910f363ffeeebd32f62b48570c7fba6e3de49847ae5693bc307c84acc6bd19ef789caee894e8dc97322fe06236eef08b747d0a7475e4502e6b9538158ad8107438f0a688ea59a6dce6879f3c}
\pessHexLine{80e33e1a9e44810f3df209bbf811d2b031eea2d18a70a490eaba8ddb7af583f468932e8edd86f516c83aae6ccda73a529fc4337f42fd2f4aad5b520d377169b118eca596d20cc7c03f25e5239daea3985c960402d7f8bba6c67bb5e63f7f839e5a413782aba33fdcb9f6e93654ec7f3c74f31f30234f1dddf640691be14a96b624160dbd5ddc6ab5a34bd43065b41446ba3bf7cb853f24e9807f829ff381b5b8}
\pessHexLine{ec66830c67168c9ca7ccf48fc9a93f50832483c48005cc3250609a833648d9dc8236c21fc0f7e4c85fc214b2efabeeed2789b9c7ace29684075896102c1eee2d42e8f9aacd6fa94fa52d37df7ee32cb8d82619aab94def3bb57ab0ed35d685c44e71f7c1db01057effdd707b29f76a6e55d3f274cd1b87eb12aea3e8a178f1442bcc0b4b5bfd8d120b2f5bb8ef4ea35f87123129f92e16dca79cbad1eb6643b2}
\pessHexLine{db5349f97ca409ae45cf071789eb4561f0cc10b84efb1a0a38a8cbba059295393668c63a4583ca9e918c9aa092e870bda5e0b9dfa8b8befd89ebe15d877d5a9ffb77a105b53fc7342ac0362d7046ed4b63be39200e9cf4367b1e4d0228f505eddb4f17dbd1d3b0b51e98fb414d80fbefdd4220bab60779360f908f94b492fae397d458dd12524bd1865d83a0fa01d316a3c3ac0e090e46bea13cd6a66e154bab}
\pessHexLine{8b82fb48ebfaf8315d607156b9ce725e112b9bc65269d790304fe7153d7c94451c8fb6df5cdc42167512feb145dd646134353cae11a505f4c07bd96b2d7125629bad079da5c362f0ee8a7051f799b7366a1e4768991336571301bb9abc3bd99dec86dcaf6d1ff841a6053daf0e7556e5ea36ac9b438b38deddb381f7ca75c4e4d8e0a24215affbea05a91cd04de41e6f9ebe84fa0dbd6398f3d092902e22075c}
\pessHexLine{af55e46be62e36b438f069efa07bad0d8f861945b26daadf24b7c8fd06fd5708e1361aa14af8efb6a7f2bf504b030414000000080000002100fd6afba8b0070000d21300001f000000416e616c797369732f515241434d506879736963616c42616e6b2e6c65616e95585f6fdbc8117fd7a7981e5094a4145ae2b9b98b01b7487c7708d0e4e05a451234888915b9120993bbf492b22c17058ae25efa01eef1de}
\pessHexLine{ee93e593dcccec92a26829ee05712cedeeccfee6377f37795969d3c04b258a6d9dd7e1dfaf5e5ebcbdccf073228ab7c2dc48f36a9dae6433ca0f9d7cabd37521cc954cb449af442347a393677f800b51356b235330bc51835e8280449755211b0999289650b2f2105ee926036df2558e9a9f95a2be19dd89224f45936b05425925aa6ecc3ab14b690a4ac3726d9a4c1a68c4a290213c3b192951caba128984cb}
\pessHexLine{efe7f37d539c11ba920aec8691952088fced42abc420b4f779da64efb5b981be7973294c929179f043aef246be5cc82217ea52175ba5cb5c1456f1657ea79b974922eb1adee72ad51b24a29229afc38536680999e08efc8390e365e9a5d12b23ca1eba160f4b5ee94d3d52b882fcadd95ca8ada2512d9b58574c4b29ee5f23ce662145534334e53f8303e8a7ef64857c7f4b7ba3542ea146722478199cc1e79f}
\pessHexLine{7ef6e1ec1cb230c9b4ae69f56436f5610cd175062707d6673b153f88a4d1063cd553e445d75f4fc7d1f58bc053e3998f7f83d3d108bda68d2cad585c218728f24aaf558adee8eb420d8bed08006306ded1b73b6172323f5ed069dc91f77812f85bac977f046f36fde6eb6f4e67df46a7e33fcfa2c07b77ec5a6bb382db16ae5748829e7dfedfaf0abf2d44211446d2194401afa116f0ea0c5340d60d2d5f2b5c}
\pessHexLine{8e825bb41491006e3293d9d9e79f7ef101f7dc8a3346f17ae0ddf2ef6bcf9bcdf8d3c9e9d4dfb3f48365ce1d9bcd02cfaa3c89a63e1ec9c49db436d474702f5aae449aafebd0ed66ed69adc88e194262dd57521421ae2107b1a9f4068ddd6242993256ebd2e76f95aef326bfcb9b6d7765b54187c0075472fa84110018f4e85454df18a16a88c1ab8c5ce6f7b1a1146a49f47b671913816941a13b63795f214c}
\pessHexLine{d5b0b3fa18599051657f620f398aac9f2c101b1b71a9d33811e831e750162db0d498bce908e20042457b2e44655eeb8661147fe819cb1aded042b92e083efd42f498b04aae622c6c59c3f007807e144d58af938444e8377000b24a0c268b614c4ef394fb3cf40d229ed2be03f922f8609959aba52e5c2af142b5ae33be74075890b98384eecceeacb686da780a673be905497b07abc21965d35013529775bc39}
\pessHexLine{7511ab53ad2f304a310e3e8ac962824e9fbcf984db1434cab927b4b1e47907592ee4b2e1101d44af6fc562790b7f8d899d3e37363347fbfc985cad46a3b6d280b7c1348337393acc9689b42b180ff8692e9b06056ac063a9cfd57021d4cd956b7b7c146d76a95de70f92b31b7b83bc47190c801279c37648359e95c00382c6a03739727423b7758871b1e2583dc5a21dcc4b5114f32493d89964b8b13263f09e}
\pessHexLine{079bf6e838c23a13052535af356b7d08672136550aa1b12b560825e07fc342af2214c1cd5d91b4cd396edbf7bf6e6103aeb2ff1b3efe28ff298d86db4fe0194c26a4de601941a26ff0087648505d5124dbec1871a153a2f3ec7c83dcdd9e9d63e1b4f6c240871f2678344cdc0cd17279bec7ac13ed17ce8a7b17dec74df3ffbece4927adf4ae4dff2e7161cc761f00affc0e15f78febf96ef0614e5a6d9da7c1}
\pessHexLine{b3f726e1b2102b1faad0c87a5d60bd49282b731c33c25254161d857f8d539ccbb47dcf4cc00d2143de639a60543ad903f6ce0e683cbc5090928636582871934ca815c2adac2bad0ab8e76ffe23cf8e61ca3fe710b71539a3e4ba3f1608d32f32d5066d18523a6fe0e31396650f131c29e3070ce9c71f3eed93564df6026cf2846ace813da0bbe8fa9bdcb65027fb71d73239c100e933bb07ca15b25e4e90b5cb}
\pessHexLine{a25fbbd460b8e9e2c60d39756917b10a85540a78a051fea8d0581eb1dd367606ff2afdfcdfff7c05e77fa16ae83450a9df958bcae4a59da99a615144512c06d0d80ac4735114d83ebb0be3368deda4c125d2eb4660d28d618cd7c410fb21fa82945506a76583259efb929d222a5bedbbef431d89ccb1ddacc0a3de6bbb16ce9fb5fd9ee677dc8a25be4d76c8d0ccb68974f3269dee7521ee3d1122a6755c232f}
\pessHexLine{d9ae1f867edbb6dc1e37fad847ea7295146b4c69f24c5dee98a4d022266dfdac6c25a97a888851f00eb501a69a089e3d0fde833acaf2809cef728e3a61b6a1bddd8e438f48416b88ff2f71618586dcc4345859a43103b2362867bb6fa7963dfe58ee4bf4b57c51fcb7808fc41e6b1ff60e02d0305987dfb19c0fede80e011ce3920af7bc9b6a7607dcd6e2a976cf388e767c5b0b3921ba1443a9a6dbaadd60cf}
\pessHexLine{1086fcc5bb7a7ab3b1188f7ba13d99c8a220ad0b26e739cf1c184cd751c077a09509131af37ecc44900fac5c6752ef8cd7eac0a9c445e6dc6ff13e1d3b37d43ebbb4c00bbab871779c3b145b3bbb393b70aa212bdc748338662fc6115d3e56c3e19dbde9d1418e751ad2165de4b171bc36640cdc0b46977225da6b71e8e217496ff86adae18b06e2d3dd23623ec4f1fa1829c367828f31c162aecfe203685799}
\pessHexLine{49b5bbd2be1fe2fe51e712c24033223a4234f0fae028fe7a927133efde0b47e74f6485de85cecd6c984de9a31e1de4b51be6b116bbca196368774fcf656ee8c9fd981b7439938fd8f6c65f04f3225038d3923bba37338d08e901353672d1fdbbc1e54b968ee3b1b708bc456f6ec6fbacbd2d0563cfde1ff4fc3df67ac944a9d0c5a38d86d1a1c7109b3eb1d0d91d231c2be8e7f87f71fd06504b030414000000}
\pessHexLine{080000002100ca0c9a6d2b0700005b13000024000000416e616c797369732f515241434d506879736963616c4365727469666965642e6c65616ebd58dd8edb3616bef7539cedcd488da2c4eea2580c325d8c9349a6409a4e330314689008944d5b42245226298fbd4181a02d8ae9e52eb0978bee4581ee027d8a3e8a9fa4e79094e4df49da0536466c893ce7f0fc7ce78793979554064e052b963ad7f117cf4f}
\pessHexLine{1f7e7691e1f38815174a4e152bcf167c549b5c8a5ebe8ffa5361f894abcf553ecd71e34ba95ef77af7eefe09ae320ee65a82f43b777351d506b42ce65c69a8356e2349e54e818992a55d480b265ef7147e81e2d35c1bae400ae0c8b50454ab00232d61c999ae151f836665557015c3dd7b3dc14aae2b36e270717679b969d0b01e4fb9891fe349437b88acb880f365aaf2716b253ce242f3d3628a7a9bac7cca}
\pessHexLine{aec10a69099c14789c8bdcf0d39417391317b2580a59e6ac70322f58c5d567725c174c39f6cb7c2af8f842f149bee8cef2cebb34aa1e19b4a527a418c912fdc4d28283e623eb78cd4d222bcb51b2c53967caa49c190d838fefd3bf2d82e77cf488572683bfd05e6fce546ec505333886d577ff0ce1c533fe155712662f2160b8f814dd8c3b3f85106415becf1e0c5eb1b8e0626ab2b05748741e0869983de183}
\pessHexLine{72f5cddb0fe0e4138c1d99f3d492c16c870eb72b4b175817787f381fc4b4c9148719b018fdb97b4ad19c12106918f7e3fe0e8ddaa119f47a95cae7cc587449c54b2417bcaccc3271eac29bdab9e16b34d6db5a87f8e07d82bb27902e7b002329b48d8c54f8960b83bb1c9fd435bce05125af93bf21c34b6006325ce60b363210a0764981e198245374b9131a5752c32c0c91ae37e613182b8455306cc2710c1d}
\pessHexLine{2482cf5d1c83afd05f96e7f804851708395df1112997314c214d9e83ac6af64aca0cdc24a278603f7db7f7292d6f3b61e638c89a5af84c077239904f69bb93831f2f7fd82cf77bbdc6bd644b62555b3308e50204d64ca7260cc358d6862ac089cb882b8c62716a0ca915fb14ded06008ab9b9fada0c739627d4b9addc0330293971c14cacec514089ac7abeffe157e18ccecefab20e8f7edd3bd3fdf476706ae}
\pessHexLine{38e89162669459fab00db84c0dcb05ac7efc0f423f2a7894b222b296473ac3d2c7b589b0e0ac7efcefa13024b7fb3a63730e6744e3cb5e82eb49c54ca6374cb755cd7b9cea803f1c501f8f3f54d002efac051e6add08f58e3e2c313a431b1c144b5fa5083a549a1b0fafbb3beca2ad6d1d4b14d775619a380f9c833f82d50f3f81ae4723ae315e8d642fa3097f13d46075f376b18c7efd25582ce3feea877fe3}
\pessHexLine{cf807669e7eff9eae686d6a3c09607c88f9b7c38e97607bbbbb0fafe1f0d34f62b105ff37c9a61a26a89c0592cc393fbe116d2b6185ba8ed5472ea76312690c5e00612c37742b191ba5fe8ac4ead2a1b700db7f06ae1f4c486ce85a5a03abe3780f6a8492d30fc892d985dda7609da0fd7d1f404bdff047dbc5fc10eb89e3fa1cffb9d33082dfc6cab3c3844b46deb8d68ebf51c9fb0f182a030bb5283951f1b}
\pessHexLine{2f0e13c7381760458139dc813e3c80c12b113a880b6c988fc819c770e9ebcc1c5ab61320753361c950659fc915ed58e59ee17a5ce1c0b0c6e5c9db02db348f2a7ecd97f18c78291fed1bd6fedce4731e0b7e4476832bff0d69d01ed23681d88513491c56b58f5fbac4409715831707795ee2604585d0499fe4c4db262fa99c6057338a42ec92d77b84e69ccebca07559bb166ee37b1b9a0d285d9f6cfc5961d8}
\pessHexLine{13c468d215c8dfe72b07c70e45ff37b7c113879edc61b385c31eac52097887f76826be6b67e2aa9d1561c268b6d04073d028931ad321e5130c959d6f9bc119ece06ca7db26905ea7848b7125f1c5c77275f32d5c81efc29821f81dc150d6628c5eb9b2b5b579eb9a2bb1bdfddd4976a7ff80122cf222d0cb8d9f3a9bb71abe775ce7fa4daf75fa1cec28878fd860267bb0b3c0afbfb8831f33f5bc16f19c15f9}
\pessHexLine{187917cbb52671bbeab7f68a43acae870457205cf93f5b543810609044482392d8376fb028f553056fdc9310506cba71fb18f79b5cb3af1bec57d130ca4c94a5d1b9177310aab5c8116125d6e274bdd87712262e2a54bccfed43e200dd150e5c74057c7bd2e602bb264ebd6f260e4c0d80fca4dd606f12aee175da21746a114ad1c35215e11705dfa170e2dfa6f8beebbd87d1b8359c2671ea5282d30e1923c8}
\pessHexLine{94871f06e24e3f7c358e3c3dedd80e55f0444d0ae4b64b783264a56509cea10c63345968f86bb25e8d9e311397759120abfb9950610b68996e050505ecda2ddb450230add22f490f61bc3b52dd96cb8d23df379bffe04d2f7a5702be63a4dbcabebd831d1c9eecb050ac11dc3edcfdd101efe0906733b6f1c4ed5788614bb72f95cdff96cae6284a8fd6937867f2ea1a880663b378bd1060129b922d1a157c46}
\pessHexLine{9aa30db221257aba4b961e6d644f57141afcbbe63ec35f8491bff7d82914fd41820277e5495202a6debafeda18f53714c1a29946b63047d874bd369b778cf67eb57ecd69984a2924202786b3cb47bc7ae3154cf069a208086e08a03c1c318d77731e9795c26906cdb7432baa4e51c529c14f1fb959da8575025bef7a98a3f4ff7dfeb6f41b504b030414000000080000002100e031ab9f340800006b1500001f}
\pessHexLine{000000416e616c797369732f515241434d506879736963616c436f72652e6c65616ead58cd6e1cc711beef53740c0498d9a146dc95edd88c6840a42929802233bb8c02c43007cd99dedda1677b66bb7b9722908343188173cb25c7c0971c92635e240fc127c957dd3d7fdce5ca062241d44c777555f557555fd5305f56a532ec85e4c5adce75fcbbc98bd3df9e2ff09cf26222e6b93642e941be4f6c5a89d428}
\pessHexLine{887323f64b5ef0ab42e8c1e0e9935fb0c95aca5cce9f987c29184fd3722d0d9b958a9985606909355260e5a6549966e58ce1952d05d76b25b2015f56453e834a9397922de065a96e63f686df966bc3ca4a28bba3195750b6e06a2e32a645c5b12e0a483e793a907c2974c553c1cecfa6d3bea327eb6c2ecc008a24731b8a0e43c9cb5ce646bcb81245cee57959dcca7299f382fd2197597973caab4a64e7f9a6}
\pessHexLine{34bd157f71abefed7a29549e4ee90e424d842ed72a159a4d0557e9e2ecbd48d7f6565f0aa9c58b625eaadc2c9617bc12de9f359766bd9cda63a7b94ad7b9a917213e90a524f8d6866ce2d229691b686192b2b28a97fcfd6bd83257821bcdc69f1cd29f070213917e292ab360bfa2bd4126664c1b9c79c95340cd02c98ed8fdf77f0fd9d1f1803988de02f28d9870f9ad8ec506b13b414833162022429de43025}
\pessHexLine{4316b14f0f0f3f1f06e3a18cc6e1e5332c041fe3f959e88c00fb628f8da9a02d179d788e58025e26a164ffaef619baf502bd8c05a3f1e1309829e40393d1288cc69f93a323ef51a9c40e8f7a7058b586cf6b41390c9448cb8d50b7f54ad4b999c46591e550bcb4ea930a7904d51630e458c7240c5dddc2cb4218f68ede365ce514d8e48a84b1535e199e4b76ffe3bf5e1e7c75901c24f73ffe9b04952f5eab1c}
\pessHexLine{720bbe11ecac632598ad253c3ffea29fd3bf9739aa70d9e4a1057247287d5818b38e24e5ec97ecd930f82a1a0f81e730c013901c459f7dda3c879763601b469fe19910b7abcf0e6bdfa61ddfbae012048d89b308a7a23a87ded91c8a9041ef28831c4cafe8c4763e544dadea78e445cf6d207d3e240f25ac57a7ddb8b421ec39f52a7a159de3af4ba4973e85a2daca854f97b9a86341ab13172497255bb6c57b}
\pessHexLine{d8e998984617c360129d2273ea0c6041c1e0087b8330bbac0c56757e7efd56fc51a892adbe69c5ebb5a0880b21e7661129ff1076a402223968f9e13bc6f1f3075644913ac0f373b68205bd0406d85fe17d7cb943553828ca948aab348e9c3f92f777df7d4469b6437a4b38bbbffb735ff8e9e870a7d89d1353fbc45e6499b262c49ef422b4064a47c7b80a8147d6e8c71d4a1b5e22705b2aa6ce0c0edd7fff8f}
\pessHexLine{f032084623fbf4f4e343dcb585cd009489cb93a9106859a4bf7789beaf783df1d1ea68b9c612aad1571ad1970a3d33a242eba686c4190fd3b2cad135c8efa1b6ad83c4e9921dba3e231ed6fb485af76c7946ac165c8b5744a0b62baf282b7806395bfb9407d4b5e925d9f022cf68c91139a15873b9b6e5e75d08728944d7c296535978f6d8cf3c6989cc0e3aa54c7ec76e5228c8db5a678fffdbf3fe82148915}
\pessHexLine{64c634783c61a7761c406da1bb65b972fd11238664824ad15679cc2e308588f7e0059a496eb8cad8cc553e07eb6a515853ecca720b43d596cc56b24649a3931a4c367690719228a982e3928c63c4c9311a318fa71d44eabed70d163184aebaf4342502396b6f4450b300946b311f5342390f31aaa4b9a6e4a51daa5928277fdceb89cff5f12721b3d58ca484c15eb01c62335c8bb0ddb165d4daee54ad50e517}
\pessHexLine{5d4b7579467c3311b3c2611ca77e58a97b2df913ba289d22d4714a30ef53302bf8fcf42728693b37257107d2b44bba16513af3014e6041a7d64207bc21c83a1556e7981be64e01ab66d7318a830d713c1e45fd8295f6761728fbe237a800af848a37ea648253ea28f7246c2f3541f2f84bedb4f77fb96018a35ed091ccdec681126c46198b879b4b58b0a05eb47a3ebe743a8f76a075ffd77ff6a728b25b0f3c}
\pessHexLine{b6f92ee835d8222e6be2017125fed5db277a083b9d14c7639e65090627fa4fe5f385b149d65985b9c00526f1e59958065a39cf162bdc1aa8c4002c190c729916eb4c30fa1cf9593051801b94281647ac3e6121694eb1235b0a8f258415ee4e955bf0bd66c1266c21ec8d431e43a7917abe75c5a9de84edfc7356eb68c624e7faca1ead5dd93c02f416c41f786f6abf27f3dab14c484f4432c475677ecd3ebac5}
\pessHexLine{0f334f6269c2df20a1b31fa299c4f79024249aec4fed3e867a810f5ea1690070d98eb88c87d424f74797b6efb0adbadb4dee8ceaf00741cb63ddf81bc07e1db574e089995d1fd14c616714ab31e87c4d90777667387d5068347838fe78ce2affad4b95158c2f3bf9780c995cbf31311241ea44acda1aa41715d6fa2c1a236bbf33b73817a18502bc5cd3c48d2abeba656b392b0bfaee2116fa35c3728eb0e4e6}
\pessHexLine{162daa1e6d48b871b7c207348d12c116ab742efe905b1ededc2ba35f2cc0591cb15b40b388b146d9a7aaf2c63a68733b5996599272dccd557a4cee539c212031b82472bd7449e84ac1e631c94355bcac94f7a865a83a96602a0b28a84324844b394b6a0f1c51c14217146c3650a7dc56788755da9aaecb9312b1b1415eb576a01676660604aa4dd832878f52b70c9b8f95dd66d03146f0062ad2059798b0929d}
\pessHexLine{f11f3efc3226da8ab6c51e321b46a7d7d0ad6ed8d7f77ff95b9d4170ec9b7acb7a2ea8effccc8a61ee43f62776f4f6dbbe3f1241f6d1deddc9b926d76b175b87fa7aad74a6f365857817eeb0c21ce74110f8b6abcb21ed16958fad0d6ab0e57db81345adcbd4e2b8486ba5f49bb2e6c3556f45bb613d4b7296ca1c7f2caebdfe26fb11a38396840e7aeb945ff080aec2abaab865dd766cabbcd9e996130bfefb}
\pessHexLine{9fa363aae7d0561610f8d3172ec11f5aef690f3a0021f96529a598fb22b3176e8db83dea120ddb3da2da066520f05d807f8fff32f17f504b030414000000080000002100b5ce1d28ba040000370b000023000000416e616c797369732f515241434d506879736963616c436f7665726167652e6c65616eb556cd6e1b3710beef534c6fbb8dbc8e7c8b5ba7909c042ee0048e6534400d7741edd2dab5b9e48aa4}
\pessHexLine{6409694e0d8ab4c7023916b91468fb04bdf751f424fd48ae64c93f2dda22160c0c87f33fdfccb2aa1ba52d1d54c62a5de54ca4af2a59a8ab7dd634bc386143c14d146d6f7d4283aa9e08cb245713439a5d51aea65cb311efd0909f2bcd292f9532951c11a3a69c1b678d5851686e0c295d709dd2d6762459cd4dc3724e474f0783f4e5716ffff991e60dd3bc8854c3253de1d2f07ed5123d314264b6ac0fe173}
\pessHexLine{9373c21a7e83356075235c0ccf5531114cf735937909d5607a3db90326a6dc6cb08eaaa9b274bb021bacfd366ff2d2bd3c77f91d21141da4be62a22a98453652c95cd5cdc43a2364786e2b254320fb82195fa1286a74358538d992a38a3535acd2199f72690dbdee519f76e964def03774faac921614f5ceaee93ee8273c8747f8783af677ebe7fe5944f88b1b987115ec25148f5bba0f9a83eed1e2fb9fe848}
\pessHexLine{ab068c7330fa6b8c5daf2fb8f581d1ee1e0d91a6536f203c91e8f6de63aa59e358638aa155a4f525b124f19a4e2bad916d90364e1ac548bb09ed51136e382ddefd7aa7e43924779ce438dc9cfb00e6b08cfcb5f23a38e44a1aab2739408cd39f7f90a9ea869414733a75221d04e70d780288b4003b5ad471b9647cd6a0379d5b708346d35e862ac2cd4853d7d30891cf2c317f18ceb39c1900a544f5384af2f9}
\pessHexLine{678f430ca7a57719ac643eceb38f19a205e00dea1a78a19299abe4b280a12bf0bf9e0c8e7cc620df6c444a591415fc9c86ca961ef6bca0589076f8c1c6a0c5dbf7404c21a8d0e440e5cfa72ff8d71cad199fd1ebcbc07c133068382f8c83b39bdb78e04fce9a3790d025c0e641871e4361e5f092cf21368627cd59d14352c211d7aaeecedb4e1c8e6eaaea0d557d9f6a14ad06d0cd75e6d79bf937e986244b81}
\pessHexLine{9b422c7ef845a482cb912da1533a1b8506532f9941ba72d2cf26d2af86f44b79e196c4945f270d653775f7cae8202397e18471ed6ec571bb21d29c6954e2153630896477f1f6e7e4c11d573a493e8d77b6bb0f1f76bdcc37b17c801145c4de2042b5e89a9bf1d8a1d511d74544cea5765140256947781d331be55e0eb05b298714cf10791b1c1082c3805b8b0deea051082fbe78f71d559ddb9b3ad53e0a581e}
\pessHexLine{635b2c4b46b384aa3da36a4eb3d6cdf19a1b7dd38df6e0fb27373a34ddacaa7e879bb2b2ab6468f1e3fbd6a15fa637d0be5ab001eb4483499d7251d561626761fb1d3ac26dca75e6b167ee3800950c30e02c2f919f1b1eb47dad85ae79f777ab6d938b7976dd14ec38bfc76674850de319df62d50abfe55b24a032585a826761d7c4c33949a5eb4c4e6ac41007e75b211084f0e8d1234f26ad7a583471cdf4a8}
\pessHexLine{927822b40d4454180696a4de6ac6c7ad388514965fc4582c7b5e3ac088656b3cfe0ea1bfb6f24ef484038fddd4cceb7a958bfe88b9b428c1b86368ff5f2e9b59507cecbea8e9ce3217dffa03d73726447605a099bf994cd7e530d02d40120f1bd8d157abb7845f079999d49d17cce2606c86e7db1931bc0fa365a90ed2b6520e3e59ada44294eef74596acbeca86464a15777d97c3fdccd7430d2dc32b6ff1e1}
\pessHexLine{b7aa73d129171f7e77e9384d7c1c300e0e76b350e9506748c65567797591789dff6257df6f57afec465c16eeffae77ea5f504b03041400000008000000210082fa36ecfe050000e311000025000000416e616c797369732f515241434d506879736963616c446972656374696f6e732e6c65616ec5584b6fdb4610bef3574c73226b87491cb4288cb8802cbb4802d7712425716338c28a1cc95b2f77a9e5528e}
\pessHexLine{5c14488d1ed21f50a0b75c7a68ff967f4967b92425eae138e8cb80ade5701edfbc57e649aab4819664629af12c7cde69b5bf3d3aa373c4c41399e6c6e337b17472e979f7ee7e06bd330473a120e61a23c395cc400d21d59832cdec73082d212052224fdc3b4312298b638c413379ee691cf1cca0069dcbe2652ef950e90422aea39c9bb0b091a24e725368042e2391c798c1394ee1f8592784bbf73cc912cc52}
\pessHexLine{16211ced77bb4db4bb793c42e3a91425b817053e42f03c67d2e4492b49051f126ba1bf241ecd9ca8486d814cb61dae8af698c52c613a2ed5970ae548e0be8c54cce5a8415c902e68af943e77d84b6a57e53a5a643d2a82b6ff16a3dc6272f65e7119ab8b364b538c8ff8449906a5c70682e2b48732c3961829cdcd59d263294217998ece16941dd11bede47b3c3a4793cd939c4805ea304f50f3a8cb2874a83b}
\pessHexLine{981590334f2af23aa102b2a6217345e16568fa2a2d4299b0b78f4993192023fd5b5fdeb73f0b0c1d8cf6303567f0957de7a59a4f9841108a9249e9cf0c93142cfa30b8fb127c09db70fdf3af017d7cc3a599927ffe2e372f310249c41d0f2a7aa886fbe39c4fc02702f85b6f6410c0f5873f1c37bd25f266f960947d185255f661e76bd043d178b8fef0a7b7165ac4d2c3d7e0b708518fcc067052016b9dc2c9}
\pessHexLine{a19298a4666a1fb6e1105fa356e0672ebe2c8556099a801d32134aecab617f64a0e6e8a72a73f6274cf322d2be004dca0ea8975c2cfc71159593d2c2f8d47330a52a3be98ebcbe7a77c73ae48b50a01c99b30d5d1e8225e6f8faeaa726f3bd07f757b25d39367d135b52998ed4196a94a6c713a4d067604181fff073df1e36b68265d956256b6bb915c71ab38c1cdede190760e36091da3f57e0743c5856f1b4}
\pessHexLine{52f1545166aa8170c0a62a3737ab023f52294787337068ad33256e07fa8b658b8795c5620475a93394eed0040c23954b638d2d89742a11aa1e6eb03540c1997ce10664d8a926a7d53c570903d2b10d558ee0fa97dfa14e2a9559c2847d3f8647b0f56645de036f09477705f47a76846e5aad74802634c62b849d4828d4c8cee76779e13e8c97e4331d55d2dfdb3c513bf0091663b8b47a73aa56e4a53a2d27c8}
\pessHexLine{36d55aa8acac32ebe592e4934aae589d6b7cc18a292bf4bea28d993956a08ccde5cf2e266addf7ef80d1dff7203636f4269d1fc1987213e3106411065b3ce0733921ee5da504b9668f5d3b16e149519cf34f6ea6d81176b9aea46639b5cbd8961558f5be15625688ce6cf332a49e84cbf081e7a98456c16cbe10b7472b5c694c8ae5de27a517b41b57019bf3c10561c844866461a7102544652089b4bd0383a9}
\pessHexLine{038f6f0d5cd2515fc0c94cc5e647bde9d34214d3532b39141f073e60d1f9ad911b9d3be07e13791052f450175efd132e94da6a27ea92a91c59d1cda7738565087c87860d5d23ba88b1abbec6306fce6c7adc2d97c872b3689c345ab34756e8eac80d7df04bfc7766285d3215c5a061b8e368d3bf670a68eadb651bf3495f603f433184300c56138b194a815ac22714abc71ddd28cd010e49ef77db3b15c81ee3}
\pessHexLine{e2934343347763eea6343a3413076466de8921b313859658c4338ba314ca089cbd7fbac7dd3967c9f472705f34c25aadc4594ae3ff21c2b7f5cdcd45f7bd038b957e9b6128d0406e5b73ed30ba7eff1bf876720761364d1292f1cb1c1306bf6c82599ffbfeac42e719200fec459394595d0e2cf5a1fa74a4b5f999cd25940109ac1e521f833c479d875e230f6637de6a5c0e2f62f8e1b8bce8fe38bbe81e9fda}
\pessHexLine{fbef1eb4e9951d898c3af4b8b1a2e8699b9052485ba1fdce4046f7dca155e108dc739b20d8f9dab6ac35c43d6b6062034b71b1037111dae0bf813637e577601edfecd802bf3d639b835c6f9da2e7fa03eac9f3acb2fda2883fe5bc4e5a89a59132475bcc6b45afca65d9e27cb3f471bca20a0b148d9eaaaf2bae41a9a577dde27350fda5cdbd58997525d50b31974325e2869972373642e214d656376ddd6d36}
\pessHexLine{2e19a733d7ead6bac1af59fbad71aae082f53bdd774edfd487b3be5974b7b67e1b5fa98e371bb7127215656c7fd7ffb7e32f504b030414000000080000002100148b05b483040000440a000024000000416e616c797369732f515241434d506879736963616c456e64706f696e74732e6c65616ead56dd8adb4614bed7539c5ead9468b56bf787b2645bd69b842d2461bb361452ba66241d4943a4197966e4b5}
\pessHexLine{09854243d95cb6d0cb925e04da429fa28fe227e99991ecb536eb14420d663c67cedf9cf37d67ccab5a2a032782954bcd75f4f5c5c9e9d3f3827e27ac1c2705a64d899e77b0ff114c0a047325412a9e73d2dfe7a26e0c2425e395864c2a30a491f105a62124b2110653c005268de15244de489a026a592e85ac382b216389914a0353084921350a8891dca0f3d33a672275bb4a521e8d8e3c9b044b9c772e722b}
\pessHexLine{c712b886b365ac78fa681d2d24fba46c52ab63ed6b54fb86272fd07849c1548e6dc282193e47b8922ad52e56854c378af2968d4964456a5cc0ed7244b07fe00946a7354b10ce1f8dc7fdba8d9a34a748b2a62bdd4a0c1ea2d07852e6544553544fd81538d38d426b0b8fb9e0064f622c3913e79ba2b53ecf19dde7a92d0953f015d539473536aa490ce5ee09292875aa1e8b4b048d8975eb69345359bb142ab6}
\pessHexLine{3843a64c8ccc68187e76683fb7142e3079883535ec737be6d58acf99719da1065580a2b4558497191cc1ead5afb0fae917bb7e0f7e419211f527a52a66011c79409fd5f58f90871b794e823fe8fb035440bdaa60f5fa2d08e724eb7639ed8f8e215e92bd8c0da33eacdefc791aa6e1d9eacd5ff6a8a013851917684fb24690c5f117707acf17f707c1651a76faf6646a4f4a9caaac246b27a2c85054cec43f83}
\pessHexLine{2a888c6242c397535220cfb82078c23366a2aa29a764da2e99215fbe15d7f2ca8adb85c44ea89b24b152bb5aef01a481e7a59881e6b9c0742ccb392af0676dd902f8f6193e472561f61df88c844fb83674f236a042d6b49f3d185eb2a844919b828a794c99555de31561d4e25b278a99a480193028ea361aef40d1867b29da70d49d39fd226c75c57629b4818c34c4c939dc87013c80e1a5e8a2759ede893677}
\pessHexLine{b1d678686f374591d6922cb6ba3e81511f223728983814ac7723bb7366e090f181350a3b1700fef068f5eab7e0e0638727db11d41afc5e23da9a05115dce8e9b9b0cc8dc26b15886f0cfdffe62190d56af7fa765e872a6b39f81afaeafed41e8b3c852961f3d274ec22c08e018b614867728502d3681e0bd394557c8f382e0a5691c513ec1f161d0cbf331373b6e05be3f8175615c2deef933b75efafe60d056}
\pessHexLine{e793434ac71fc136c86eb3ce8471c7b9cd389fda41ee4081ee67345823c36dfbe67b61bcd73970c36eec923db7e45d7c23d58be8e655d06020ee594fc2c2848646d23a856ef498bd9eda282ce2307e572ddeeb8d894938b2fe48774d7482abc516ad842ac7208082d1ab40f5b08efcdae5398d2d4ea9d22d1829654d9d748d1af412a9958cc3392b394d1e6eba6c3a7e28d44d697631773d74fa4e2a2924bdaa}
\pessHexLine{8480ad4124b3298d7981f95459743830b80194306d4829aa6a9a32b66a34aea6f62ab6cbf192de5fcde9cde366e904db0ab61c1b4277b4ff5f19fd6163688bd0fda936df666e87acee31dcbca691a2496f15fbd4be7b32bcc7fd8ec1d0067dccd4452322d72e325b2c6fd37bb7e3ff64f79db62de589dca263f5b063f560408f5f7bb74f3b5edf9ae3bb20b89bc91e41c07e77ffcff917504b03041400000008}
\pessHexLine{0000002100475cceab9e0600004f11000022000000416e616c797369732f515241434d506879736963616c457261737572652e6c65616ea558cd6e144710becf535438cdc0b2602bc901c99136060b24c718d6010432abf64cada7714ff76c4fef7ad70829222812d748514e11170ec973e44dfc24a9ea9ed999f55f4c02c29eaeaeaeaaae9fafab904569ac8381166a51c9aaffe4e960f387075654538b4f71}
\pessHexLine{2c3516a85d14ddb9fd15ece5083817a9032d9c9c21584ccd0ced022a271c82d0194857416a72b4740ad05a63c168f06c98811325567db87d27d2a2c0aa1429c2ee83e130a8ddb5580a628b4c891a9e4c8576d36250944a8e654a1acd92183857480f45260a613318a2b069fe608ee9b4bb3fd0870a37a54da7d20505cfa5ceccf1a6284bcc76e5ccb815ca43a16658ad90f6c48122d27dd4150ed4a1b1d2e5c5}
\pessHexLine{1e5d0976e9870dac417dada8bbb127d3237455d0dda13f6d9cd8a1d501e8929e092533f2721669a353539453c7e64085295f33aad08d4ce96f5c88f943b2c21da0a068ac7d7397ff9c6120adf7b17439f06e149556ce3884caa44281d414504db129734a0aa27c2fdd334c21d6700f4e3ffc96d0af2da9dd82ae1ed77b9a881b1134f4be193f984ce50c622240bcfe5a27099c7efa3370d32e917bf5c2195e8c}
\pessHexLine{a71a46b0f11dd8b15a599c7efa2b8a66c24a7fdfb79360c33b78b5832fd11a98ecb7bbb1c2b1032b0f73476cdbb272c1de3853905970b5fd9d0315625611d9c7311efa5547883f9780eb1ec915f167eaf4e36766ec2bd4872e271db965ba25ba3fdb6cb4275fed18aaa7d22d206675832cb35855104fee6d4c92735a49e97e1402a28d0bc97e83cfdc60c75c4bc0b9e307549fa7ef7ff212e28ef5b7562d3e7b}
\pessHexLine{ccd80c6d73ceb59a1f33fd0bd45336178d9826b7828c4643146538062bf41166db2c305e90535ffe60322015b1a405ebe66423f811d98038147f9c574ffc21b8e4ee5a31c8a423ffa967be8602fb450a3a99824a41011a6c533771cee93ba114e18ae86646c8e5cb63723e1552534a6ca3b97ef726ebbbb59624c189cbe2c5b1212c89e7a499506d0c13f8fb776860e7b9b1470188f9dac016d7499278a3df87}
\pessHexLine{b256e8609b7df2c650813787b7c5c24cdde509004b1b1ba1b53bf2492d33356a5a6816bc0d711ccffb6bbd797fbdbf96f85feb011b925e1cdfedd187743838402585fe514bba55d1671a05a247fb63a12a4ce8f6108c0cf71e960490961cf705d685a85299e7b5a500b117b9e3dfbd4d85420fcdd492d32e901a64902393fa76fd995051e47224738a336119212584d770265c1708ee9ad5661665d486170070}
\pessHexLine{e08f6e197bcc0f617c848b2086139b17411caf8ea9de76e8096e637d9e540ba5bb77caf132b392862b14d5e56c6c3845fb605127c08cb26ce8db078f8959935ac3dc03f2f533cb572cbf1b0b2a076fbb6f2a86147e6343b4fa561c77654da8f8fb6b9472dd570916fdf5046e42a984460f018b3daa52d5d1c887d66bfb8f59add7b44795a93a9d89cf4d3a481546c118dcdb08b872795842a25d2734ec45e2ce}
\pessHexLine{053561be02e2936571137f21aa235ad72f73eb9f3aa2317b695e316ad0fb1c9ff4e655d2e33375b525cb8402ba3fb55fa90f8f632f3c626de122ad3f3a028fc1cbf3e292ba25208db52be4097a5fee7adfb63ee988ba4ed04e6af149bf5a14056920fd387730a7cfa91e1b959da926a2db637875012c8c745bd29b018bae2ae933d000f37d121d7ae2d4e843bb458ee85c361b2d5be46bc14f57fa8c7ce9634b}
\pessHexLine{98081e0c13ff6bed522821a7547590fd67fcdf21855200d69675cabe3b075bedcd57602758316affae66f548ea37dcb1ce6a739a9bc7070b30051e8a24b99039987d11379742640a7254db1092e3962d6de32c8bd447e37ce4e3016f07f082bb3e6a55df51fed2e70b38fde5d7b611a09a6dda02bf31f03f1f8706fa455dabc8dd029c7efc1906fcb6d36ab39e74a8c7c89295751cb049faae36e39e816ad797}
\pessHexLine{487032a526d9ce296c0e9c201ca26e59f67249ed2ff3e47e2b389c76d0a73ec81e79a292452968cc520b78857d1a55d462c4bb23ffb90fd34aea43f0927890bb0d8f35a04f4aef0bdee49eaec7ae021e2d08d7b09de296297c4cf38e1ff042cd445213b90a735fca05c4139e9f72e8cc21f5deb44b185591d52535be9a8b826cac0ac1853499f2ac1766443f125ef64032438d22dc785389f989a7ff68991c5d}
\pessHexLine{48e51ece5ec1d6806d1dc1547582b40acdd76c2f9792ec5949ed737bcd46324956ca97e65ee71fdd9c807d8bc05072b3fd7f8afa768deb3243a1fc73715593105ec006ce5ab8eee0350f751f3f43bc76e7dbafef9d7ef82379dd7ddf2fc48dde0a5cf4fef5e9e40ea901134a00695be0b9683ceeb3b3464fb6f6560fb548b48a03ccd0f4eea94aaedcb635d8a0cef8df45ff73f10f504b030414000000080000}
\pessHexLine{002100fbf47a5946080000a115000024000000416e616c797369732f515241434d506879736963616c457865637574696f6e2e6c65616eb5585b6fdcc6157edf5f711aa008a99569cb488142addb4af245081cc79564d488a12c66c9d95d5a24879a194a168200a91104ee5b51a08f455e0ab4fd5bfa25fdce1972c95dad65bd4482b4e4cc9973fdce65362f6b633ded55aab872b94bfe7cb477f0d5cb059e53}
\pessHexLine{551c18ab47a3fbf77e457be4f26a5e68d2ef74daf8dc547499fb05f985a6522bd7589d9157535038ad33b74dce9bbac619f2797aa63da92a1b99c6d78d271ce6734e959a163908ed554207aa28b4bde79aba2e7230c3abb95455aa1da934354de569662c1f1c15ea0a9c68ae3c366b6dc9ead45c687b05a16aae59940850ce99340755068ac6897697c69eb95aa53aa17bf747155490377af9e4f878d5f8fd26}
\pessHexLine{9b6b3f32b5aee8f06a6af3ecc9d2f6c7ba727a3f6f1ff68ab9b1f046f95c5daead9ca85a93b05d1e1ef20d02adae15fbef695ee55eef4d7591abeaa529ae2a53e6aaa0bfe455662e0f545debec657e61fccaca09dbe502bf174da96d9e1eabb286338fb4338d650f1e6b65d3c55285407c50c0416ce9a832556a4a84a60d602a444efb89a9c5de52bd3b040b3fd5ca3b7af89b07fcb34670a4d3c7ba06267ecb}
\pessHexLine{7ba34ccf107a4438b20816036197ae7ffc275dfff40ffe8c29aac24a4cbb8f4604f0d4fac0384fd538123ddc5395021a781f6ca540e4725da2ddbd6d7562aa586487b0462eb5caa78bdb840b62f77318568d679641598d4b65cfb46d173b1ed56804584183b24f83498d38d1779df08de2bea74861651f20ce188b81164a4c07abed49280467d07239121f2e8f5c7ff84fbf154cec0f3ea2e9150e9ba95780e6}
\pessHexLine{f5cfff3dd97e75fdf3ff78835d28aa064839901548ca67618fbd2dbbedf2212fb3ab878b5f8aabd8e5c3d5a7bc6af51c69acad6c243bedd6e3b0155273283c79080afd0e816325a76ccec4cc7e4d27e3e8d9f8647c38fe724bc5dbfdfaabf1d3f1e3f114a68c4617cae682d2e85697c703c2822c369f43c336f6e75decdfbcd0df686be8fcb427efd6a222297435f78bb16d1fe2d3a17404005c3efc400aff3f}
\pessHexLine{50311edb6d3cff9ece21c195285fd83fc7fbc36f37b08a478541e65165bc9204faacba7effc367f4e80f9b04df20ceaedfff7595f8fece838d64ef0399bd8dec38d044e7bbd73ffe2bfe368a7676e4e9fe170fe2a123f73bbf451e4f470186c75cee897dbca2cbaa48bcbec51114388a10366d51bac882399acb3d3a193611abaa33812be50ee8612863f5729143835a2a25079d4bbcd52a9306839610309c08}
\pessHexLine{2b2e65c01f1732dfd4942e94e5a65038438229475e73d7536818695703b931644e9a02570f740b9cd9a557f279b9d06884d4537f5dbb3e73c4784fe34109432c415ec1bf17fac985aebceb32ea99342d3e714e01259ef6e92d4e875acd6dd0d1dbe4022a6d11da8195207547b66859e6820c51e1089e584a082f81dcd35bd020d1a08714334ee161d5e8d8748e4611673f7cd23871125a2f471f6eea3b63f475}
\pessHexLine{6808d1375f990cb9d056f7254152e6efb87649e77b210e3a42c45d52a077ae6083a25953d119a02905b1e7a0bc29b92ef258c11d9735ec5d7986b43ea5280470bd460cfdbe0ff23386209b12eab9be8b29112354fa3ab8c5c914ad98a2ce15b70a8cfbfed1d24fda8928d4fcbb71211f27edb147728ce8adc92bffb23dccc45c1ff8df7b8ae0e324cb2f26859e385dcc2849e2cd8bc21e392b5eec7a89bda437}
\pessHexLine{ad56db6b316c753f0595cbcb1a531d1ae19bd5300d6842bd5f46adb33c497aa774cea0a80bc7edee5c758320ea0445add8f39ce03e71610c6a4fad1ad54a1818c5816cb5dabefee9efc1a9ed2435d1e73dccd847fb6c5253cd4c91ad106275a12e74e8a01d503a5bc1a1db97d9f7bbd7b0f5e4aad6dfd31b94468f277a0decaec2f035e29551f639161feb34cf382d9f9cf3f26e1bfe3ff546b4925ed38432d2}
\pessHexLine{f4e8637b9f6353dc21ce386ea661bcf720c3f459120b3c95ba304359405da9e676cfce1951ec274ebb28122326fc1b271ec63a3a8ce98f131c43e6ea775e6ac632f46b90e7c0f7adc52d700bd18e83bfb15f5effeddf0fb7ce87cd68c110dfa58e9440414b72d97e8f6d3bdc5eb2dd4126e6555a341920c6b357275d98f2d11b893acbbd3430d4d03ba76948ea686d9c45f91caf14d395a196df57e65a2c6c0d}
\pessHexLine{6bfe2e776069cf5bc7ad849b15bd1f067145405a9ad9a4567e8177c00cc34dde8e68674c97cbc426b03415636f07ce3ae61db49222c11ad7095b1bc41c8091684e4a934d52050bc2b894d4c6c9e40382cad872523565bc04bb5f8e8e5d6312af8ba36efa9ecea4fb456749ee9efb802c4ec06577e09749bc643f5f4eabd2de6f4890aeb029c69d7a3226f48370cfc57f42d38e838c2b600037954d819975d239}
\pessHexLine{2d9f2f7c28b7ecac092e5a959ea3790de31f73c57b202185e3273147a18d4fc35cefd8cada23c8de5cfcfd0be2aeb39b2fd3ac7c93f0936c8644eb741008b6c4cc8cd185ba31987424d65beb73ce472433f3b6e67162dd59df812aa1fa2f0382709db6eb2153220e601fc710b0368e6e432881c325423f218007d7de1d53935db15e2acb581e3e704bdcfc1c00cab18b09774071a4306a1b90b87b7443348e6e}
\pessHexLine{7ffc85f943b9f5cfa06cf005c487b23e116d6567d0ea9b6d41e6b6ccc8828015098153a8fde00467720e73c7e19b6c0721dc0f316d5293ac4fa08ca380ab41f430cb57c885265999c403e9cad2180b2be3372ff4b3b23033a59eabe14d544ce0ac9d15db7da00b9d94b57cc7e4ba36c784721bedba04a02c05d6b53d39f489bb4d319ca8833b7e075ea9efb7d7f65fb0642fe02566579acaf413af74c1b5f20a}
\pessHexLine{06772d7ba1b4754d6b01e5fa6f5e60184cb8692d8f282dcc65f377216c713bc6b1e736e2ba1f39377dfb16a6f6899819d4e1bb869471dc84873d7f73ecfaa6b01f4eddec0dad99501f7ece81c4dc5fc5ebefa391ae32fefbf8f78fff07504b030414000000080000002100ba212d11070400006708000021000000416e616c797369732f515241434d506879736963616c4669656c64732e6c65616e7555cd6e}
\pessHexLine{dc3610beeb29a637a99195b5815e9c6e0adb75e002cdc2b18b2289e10a5c6ab4a22d512a49ed8f93dc8a02bd1668afb9f4d0be419f679fa4339456de5db87b5891f3c76fe61b0e55d5d4c6c18916e5ca2a9bbcb93a397b7d59d05a8af20a67ca3a3436089e1f7c01a74a0bb3825c619981acb5140eb570aad6095c8a2cc30c8cd0f7962c1c2c942bead64155676d290c2c8c68e240e80c5c8120caf2e0014d0d}
\pessHexLine{ae6d4a844258c0a590ae5cedaa1b21ef292c0537686d0207cf032d2ab42447b83cbfbede057cda66337441dda08637add0aead4eaaa654392919e7467869b01166477456a2d067cac896c0f7b20b91894a982cd0946c5d35ad1353426b51b26760d1a575e38354627981c2b8290a67e1f0ab11fff60cae507e8b8d2b80b541609d69a56b0dc22b2ee8599d217c780bc7f0c3aac14f102e69f936827041dff52f}
\pessHexLine{7f44b028d060005449e59095b0fef57772d6101efdb48848a3f41dc95fb5dae34bbed3778c748e9d0b19484ad290491762096320208f051d8004736194cf9510bd1b307df098e8bba2ef3bfa0a9876e83e054186393486d8960ec296710c692d415022f31dd90aa6d18e205cc62bb212cfa6fba936703ca69ed267b59e19089b7a915243c011d0f1516257550521a92fe970aac6f9cfad9a1382a4774e0ee3f9}
\pessHexLine{b03e8a863a8d61baa235ef1c759a823b28fcbe1054b18bfecceda0891a0a1a86039e34da9217910fe17b19d837c12597834d2094ec7062669d26b70e2e222ecc535a4b37e5c2a3ed491bf08aa6a16b42a038b69758553570b38736f576e95c94719bf8185407ffbdedc89a13e6da3cc9d53184d5a6edba261b58ca5b0da9f7a0a686f14b5832695f568cf4238c58b2fefc776745eb51dc2dd36e7bdd4eadd2b3}
\pessHexLine{121df52796aa62456cf272fdf91f1fa07a76c8767daa66013713e192aa2d53db4a79eba5e40d920b4275ed93a8a264d37bed16033d929c43cabe097c068a2539a884a3c6398ca2b83f72d30f39ccfa7ed8ee08e9a9dac82912d3abfaad41a2003d335258b44f53da01b86700dfa4d1e0dc01f60e74819fee15b88f65472197cb93a8db6a8a44e20486397133c1f73c3b27b71016249cc0fab7bf8047c4ee7d1b}
\pessHexLine{1d338793883dc784828ad54377df9f433110870cb56fb72d5c3e8db6ef043f81d88e18116504186d48f528a73453b7cfce4569110e877339d494dd15d9f20ba049896c33225e1e6fe80be80aabe0eb172ffbf59d5f67285586bb87d214d09ba2ec657eaadc8f284147a007109d2c71352534245ff8d6d9e4dc9bd439e75cec9ce654855bb766efbcf7afeb8c8b54d17daf76d27ee86fcc03172ef6ff69e928ec}
\pessHexLine{2e040ee0758fb326dd2283e9212dcd9fd8f7d386aec18d5fd301ab2c849ee1d3539a5f16410fc3de745ef2a41f532facfffc97ae5880d4cb8fcf05edbce47f5fe4ff00504b03041400000008000000210041227b89800500007810000020000000416e616c797369732f515241434d506879736963616c47756172642e6c65616ee557cd6edc3610beeb2926a748c946d9751c2775bd019cc46d0fade3384103}
\pessHexLine{d4703694c45d09d68a0a4979bd408f45d15e83f69c4b81b6afe527e94752da1fad6c3801da4bbd30440ee78f331f67c86c5a0aa969bf60f95c652a7c79bcffecbba314e398e5c77c9229cda5f2bcfbf76ed13e45a22a129e50c17476ce49b3098d852446b1287436a944a588c929893189c2ac979c78a1e53cf45ea79cb2a2acb4e1c012a67ec912680b081fc995ea91cee233ae7b6416b262620db022a194e5}
\pessHexLine{638a321dd2bdfb5ec1a65c952ce67474f0ead5bac74fab64c2b5274a5e905b90bc84bd84de0899eccb4ca7530e2b47524c249bd2cb8a15ba9aeee71327f3262b12317bc6ca922747d9b9d06b94d72ccab9a2579cc9383db8e071a533517885286231c5d6cc32291e5baae27a244a33a429bbf806323ae20cdbdf7ad8377f2d86631e3fe7a54ee9b15943bcefc18ed6260aefe294c767ef480b1ab35c71923c16}
\pessHexLine{e7488b8da2e42c89587c46938ac984d818092396e79ec98914798ecd67a031634985f4a2c8e75670cae419588deb889053e6124033c4095955883fb7314ff8d824f66b6bc29f512e28cddc3aedd2e54fbf07e4ab2ce1645d05e9a91079806f13e8196dd3e031ed0e3da210982ac90fe1a0d2d40f68efc70daaff34d3dff33814e343067f6030b8115f9add8ccfba7e056b04df392b0c620c27b6d566040a14f5}
\pessHexLine{e9613779a78bfc88062d327f5fb19cb668bb93fe801eb7e88ae780167d6122d9ef5e1b6cd1607b4361b3f880060fdb8bd9b84e19b25fd0827540831dd8e1066d084b39c7bc114cccd11e795e29b373a6ed5116924f1dfe46fc1cce7723e4e490ffc0a5a0d9691758a09ac8af30fd2a2b60fbf2e70fe492463320c92ee7c0260388086e83b51f8455de8915b79dbedbc07a3efdab050d781676a2da4e85140d87}
\pessHexLine{d0655532a7b2bf608b176c0f0cdb26769c5cb42ae72f8ed27a9c964109421bc78a068f68686588d6536532d70d6ab7b5cae0cd72c6b5e9c07dadc3d11c4a53861a9e4600fcca816da13f0a4214d46f55f41c1118baa044738a9942c58868efcb27f07a5ad2c98a58cfe5392c8542ae61c8713be797124d107a758db05beebd28dd1720085521e25e1a9d5a2139ce3d6f1d6bb190d2c0b505b7ba9d34c5cc3491}
\pessHexLine{eb11684a36dad81a105368dc85dabdadb7809f9f42fb2e4c34538599b5d61000cbc67043d220391f2ca5d66b9c81a0635ac2ba1bf826dcb74e5a696eda658b5c37cf36954d7a2d50dadd9e3a773e098aeb58d0b2e270f6b71a9eb9b8fcf58f26f497bffcb98806749a29d40efb76e41c185a1366ee5b3bc35adf873aae6e3bc102ad99e9665461246774b22c36a7ff25929d21bea9bd865067050860ce5f3238}
\pessHexLine{52b3ade674d4ebc68d9a60c273ad5728c34ba7b4c195bf997c5bbb8c07098f8d46dfe621709d98e8981567c7ee3a3137ba9bb3881bde88bfa7117e40ac8f402106196e7d999e078d4ddbd87c666259df0152730a1afcdfc6245ac5396d38c8ba0b71b4ea30db8b56c3e5c2510b40b80791702a0086f723311e415bda41ba6deb50ca0a60dbffb44ada79cc5c6d756708f23707c352ce495e91b15536ea74b13e}
\pessHexLine{5e376a810b45b4d10c3f45abe98fc17a37597ead0d3bfe9f07a4bb4ae2c6e42a973d34f65c294a756f3965849eb33e4fb35eca7b7a724d132dcb7c3ec2fd9efc7155d085a97f4def183ea18ba52fc1a2936a5669e1d93bbd2da307e778a3a9cfbab4b932e2af3fae0eedeb30ac1f8937e830ee1819ff4775171c18e7fdc1a3dee5c7bffa6b55f8f2e3df88397a127c7e26940e63a86e5f0cec3bf53337649d59}
\pessHexLine{8dcb556e13fa1d6edc77fced3bb3bb83bb3b7d0c3108de6e0577b75a972c33bd264823bb9dc6ed7f21600b47ccbde5263ddfbc0e14e08be7045c37772f87de549d12a09f62ca2f18ee5e69a8252b946916a64b483c5803cfe34562feaf7ea1ff03504b03041400000008000000210048eec59ca6050000ba0d000022000000416e616c797369732f515241434d506879736963616c486973746f72792e6c6561}
\pessHexLine{6e8d57cd6e1b3710beef534c735a59ce267650a010ea16b293b601d2d4910c0468900af4ee48a24d912b922bc7b7d4e8217d809e7329d0f6b5fc249d21b9fab312c73ff27239f3cdcc37c3e158ce6a633df4b550d74ebae2d5a07ff2f3e9949e4ba186e514ab4661263f273540873ecb1e3dfc0a06a88447f0530451fa4628181b7b256c05425720f502ad43a82dd6c20a2f8d86d234dabb7d184bc2ce1c2a2c}
\pessHexLine{bdb16019733f689d1b3fa5f5987748c38137c140699c07330ecf4eccc8aa2c2fd117d9735daaa68a5e94a2f68dc58a004a632b171083869c35ca0b8da67150a748e0cad84b578b120b78f828d3841a5670fa6c38dc0cfab8a92614b5a95143dc084191a5d764a76fa59fce903c3ab56662c50c5e3542fb66d65713f8416ae9b17f8e4a0a7d6ad4b5363349c107acd75257e6ea44d43556a77261fcc69b3371ae}
\pessHexLine{d0c110852da7cfde61d904124f458d36ca9d05125c047bd9ccd0ca722866b5424b79328d2d493f00f74b7a74ad63c3b075226dd9489f69a34b33ab1bcff6c045e6293b7e64ea607126defd444ef87314dec1e193c7fcb52530c0f229d694bc6f782f7af414b54322c10482cec8ef2cabad5ca4aa3116679433a51ce417c12ed54243712deba8ada15541c05889492c18e8c1ed1f7f7532a0af7c3aa665d83b82}
\pessHexLine{830ead2dada3d8ed9f7f2f81babcd98b2a17dd83ce5e1ecd7693c50e495cece5ec4437e9a4572b17ba6c86df2ee1031e4024fc240474017bd06207b464a045eddec1eb1dc1f93521d92b78b38634c2f9fe74fc9636a826d435e42f852f44558d148ee29fb1078a76d429bc15da2d05594e6121b5b706f2cbded1c576b0ddf530d71d3ae8c4add52b66d94a3dc9b285b032d449ae80397e21e960721e209fa78c}
\pessHexLine{c09b97f82b92d5f9db35713e2db4ffe13d08fafc00aadbb574e6e15b9893ae9b51b0b43fa7f5e16fb922d7f5c44fbb363d743a99327c68b5f1b1973cd0b737ef1fc0d177b043fa8e70757bf3fba6f0a383c73bc56ea298fd9c58bfaa6c10e39ae6059fad7cde3ba2509816b6c61f3790b39744e81d8817adf753a1c609e284db230104f5f91d95c127556c347657852ae2b2d5f22b5f7fb115da7b1c5ea5ae4d}
\pessHexLine{e70e9ed713cc077240ee54580d11a9fb32f006dd9bacd2f2b8ad183aff3d6e95909bc6a3a5fe077647ca5ddd06e36a2a4c4b979617137cb640ba56823df61ef2277b318c433632165cf4d4b14be9188577b8e2089a2a3a2d8f53e0875f7720d422399a65158e81dba91cd32dc02e244bbda38c1b48b1106aad89acb93187b150a1df0497e32a7412d6d9a9e06db392e7058987c69254f8e0cb45c8c460792e8b}
\pessHexLine{32f6708ad2f2ad1882e914c8c02774651625b7d16e6a50bb21b8fd9c7c014ceb4f687bc9f579227c37c71418dd0433c2fd5c095173cedadb6083ec1126b683d95d7988ccc5de714c3d975bfd461766eaa813f325b3532524325e41a3adef7bc96add1ba52b28f0d2bebc97986595b5063bb1dca6d44f8dbd5e2f3445b70c4f34d4a7aff99a689f43ed737aeee93d9097a696340944e3c1314fb8ced39dbe414b}
\pessHexLine{f72e7b7cf34573c541f7706f0d694f0782cee8fcabe734e424246e316da97c49ce76d9b4dc05aa105f52c83299063dba4796e592c81ad9e5b0939f0b25340d713d684b2d54c5b2dc523531a70d93d93832026c909b812b69522da75b4e7ab8084a9bb95997f1cbf26b8a484b12bafdf04f50a579140728aae5692771325e84992b6e9028d98f3378752c578d81b02332d5122187ad252e326b2ce89390452fa4}
\pessHexLine{c66a9066e076ae30e7fc1e6e3ffefbe3fe60fff5edc7ff786b697014898826f9ae5e0f2c91ca4300d2ec8e8c42f3471838e0fb1104c4fd3c38431349f4270d24716249d38a9593a987a2e89079426bf4d8a86a8bd7a54b3fd29ce80273e189e42b1ae46b305a5d6f8c396be3503090a6a8764b3867cafd2049ff06b01875ffed9aebf091ff549fe8f0fc85ef887fd8357eed9cc9f29dbd6cabfac92afd6419ea}
\pessHexLine{8a7f3ffdafc7ff504b0304140000000800000021005ae5999e840700007e14000020000000416e616c797369732f515241434d506879736963616c496e7075742e6c65616ead585b6fdc44147ef7af38f4c986addb1481504a90b669505ab54bc8a6b4250aab893dbbebc69ef18ec7dbdd2024a81082375e10bcf1c203fc0efe497e09e7ccc5de8b13554057cddae373bf7ce778b3a2944a435fb07c596555fc}
\pessHexLine{f9717fffe9d114af13960f35533a08eedc7e073e55b2003de5c0f2fcf62557123251d61ab434a7af64263454b256098fe129d3c9341313cb509479a6eb9407720c9c255390495297194f413171014ca42845b31c0a5655a0ea9c57205174ced9059ba0000d254b53475fc570fb4e2058c1ab92251c8e0e86c375ab1fd4e984eb40965c807da078c914f27f5e33a1eba24f168d91546752f8434bb476b48f1688}
\pessHexLine{fd4c2575a6fdd9214b59c154eac43b816292f30391c8949c5e3ddce03667cfa5bab0b6bbd3a109db06e99171f960c1939a6cb2fa9e672295aff75959f2f4289b4bbd7672c2ce29760fb9a8783f9f4895e96971c24a0e43ce5432dd1076844f94e53fc9920baeabd523cbe28d1ad405575932a4647275cc6da62b2b683fc7c451e40321310805d6055902154f8cb68aeb912c4d640bb63844c1fa9c335477efc3}
\pessHexLine{bbf46f83e098270f79a9a7f0113d0b4a95cd99e6904bd480555769263076f8a5f9832f2014b00b57dfff12e1d7a758844b74377c90e92f7802020ff702f0e7b11c1fccea6c0e211e4078ef2b114570f5fb9f961a9fe271cfdd684937e35ac008f63e0135ced76eae7effeb5acb12560ebe84b08f069da0d6084ebd5dfd33381d48c18b522fe9661706fc4beaa5b0b2d16625f49dcd68d780e958f0911c8f26d8}
\pessHexLine{5b9e6254cacaa89f3395993887392894f524abb48d4438f33139750a666781b55260a79940df12576fbebd45ee84799c7331d1d3f794bb88b688d3ab37dfad13dfd9b9db49f6c692a99bc80aaf3a9153aeb8d02759c131f015905110beff6e4817efdd8bb679fb9e970abb9fa68a236884b3ddbd59041407b294febc012b63675bc4632fe231a1964787276c49a873a328081389c865ed8cacb5e48cb3db1afd}
\pessHexLine{c1b6c681d768f068887d21d53182599cc81a7113956db11c7b162c9e4cf3fe39cf33269e896c2c55111ff309669b2b20c92b95708e3276c1e708ae7efa039aa462951588def87c061fc3bdaf3af2be6df9b0c3f20647628b5c9df65ff0254f3b982d4b9ccb0921c667b5f11e665bfc954a3cb7192ed80cd99c1b48765a6fce54475afcd5b697d452d79aca5c9191974dcfe364938a1766248d2843190afcfa05}
\pessHexLine{bc745dff4ddbf52fcedaeb9778fd9027594ae93a989967abf72fcfb0f501c2672806738df377092fd0f005ded3f712bf5fe237b3f7bb861a87997ec2c71a9e4188308ed4bd654444f8057bfe74110172edc1f91299d46b38f56c231c1ef99214575951c22912d30da25c10a47cdc8e6b63c5d054fe2e3c32e3dfe48ea4863684b0e89de734d5cd8328086481d3a3452144c9c087cecbc5f0bd22f0ae851917f1}
\pessHexLine{23f18a06c71c33dca8b6e21af3319a286e014b9872bc350e40b8d95c2637dc203ef247f10e92f2054b34f554cc179ada594c545f4d202474bfa402b88c77f033677984c26ff6c028607a2d302623f480d2e7e263b382f3788273c7ba126d3a47f9d9ebee321cba86c67b5f8bb1ccd3568913ece5b9f4ae5666efea879fbb70a4d5a16ad1d6810dd266389b45ceb4022c82260e95211a99fd2d9c12c020f0e078}
\pessHexLine{75a562ce6d3fa38b3b6b45d8dddb98b5112fce5d6cba70d87572679b4f7b260946c090d6046bd908d34d2a70bf9073ae96fb32af0b41d5e7caed5fe98a36027642abecca3219bb14e0d6977a3bccc736fa6b3c1ee032bb6686d571be0459f009a35ae92053db64a320c84492638a80068181fbcd247595abcb4d68499e67caa57866c46c17ea5b572a65d873f7bc01164e296c39b6c525da72c8f2310afefb57}
\pessHexLine{f0b96977e4fe4abcddc435fb11c62ef433064d8a77dafd2cbcdbc34fd45b7b8ea80f306518b80332ef9aba5b49d6bf192c36e4384de1b281a58358632b565efb2169efae144e6f10ab292607d00c043e736520b02905b7836cdcffff558512932913f822b63d1a157bdd425c136b78d75851e220401ffc700cfbbb7b94cc68738b0a371347e5356a71ae5b6d7708f189a574c5b78201361b23383cf3a938c2d2}
\pessHexLine{fb4f46b650d6186be459f8f19306df6ee252c994404d92322bca08c330dba1eb81bab2bef01e4de1c87971d42bea9c789bb9bcd1d4f675cc75733bcade6a0c75777d1457cba2804be3a7c307ef2cb52da7bb4e4e47302782b730c027e3a91f14731fd8d02d40311d8f4a54c2d51c51084317d99e32021da83682065e503887ab1f7f036e3cb9265d44b892add0bc1fc6555d8ce83dd6f1da882e28a2fb925e80}
\pessHexLine{17b1c0e1399c910a44436fcdd3951e7726d8545bb4bd768b76a8b969e2065cac758030c8e5f34e9b69c3f1f89a5dca2e68d18a82b53d6ae18e6c20d6763397bc23ac61b3354d175484166aa83c71b9d89cb58db6c7b47a1c9eadc6dc7863a1f7d8fca0d3fe42e425bee5aed2ebae909eaf8aa6d3cd86b987e96c802e36f90db7fd6ceaa86f38dc1e422fe16e7813658b06372774bd046d7762cbbbb0dfb7bd2f}
\pessHexLine{05e2d269933232ccb9e7aa1179ed81dbd0eebb24f9f5b3d91fc381abc4c346a1a5ecfb7eb9c61f42a3b05d10dad96fe699333c5c5df32c891f77d1ba5e0b1e41c0454affafff8dee1f504b0304140000000800000021001e2d0471380600008e10000024000000416e616c797369732f515241434d506879736963616c496e74657276616c732e6c65616ebd57dd6edb3614bed7539cf64aaa553529300cc8e2}
\pessHexLine{0e6e932d40bd2e4d031458600894445b74f467924a9ca505b66c28ba5d0eeb756f066c7b82ddef51fc243b24455bb6e33a5733608b22cff978787e3e1eb3bc2ab9845e41b22bc144f0f2a4f7ec9be314c731c9beae094f1ce7d1c37b709a52909725b042527e41320111cdca62c48a11c812288953109426f893d158029d9258665720518fd3494d85a48993b3294d1e7292b029109e07f0a284baa805ea5524}
\pessHexLine{49f081bf9c0a81af4250010446ca86001e3e720a9253519198c2f1e1ab57cb963ead9311954e59d102cc02a715e108f8bae4498f3399e654b2f89897234e7278599342d6792f1b199dd7ac48cacb67a4aa6872cc2e4ab934734aa20c8d7945098fd3c3298d6bc9ca028e4945b9913b65f13995c229ca222ef3aa964a037d112b414750199695d6c9c9f4086164448914b0fbd98efaac089cd0f880563285cfd5}
\pessHexLine{9a537176412455ae2c39cd416468def501fa26020663d883d9cf1fde829b46388cf60f3c1ce288740e1e3098fdf20744381a7b38c5f00de5bb105d39803f615c1692937b80a7133893920b0acf95c00b2283bccec28c86e631947000ae48cb4b187776352c430428733a221eeaf24b38b35a1844df8ecb820e8048788e325ad871123a54d1ef2396db871304d24740bb058e9e9665e6291b5c3604a14e5d401f}
\pessHexLine{682628ec781db7df39f11e308b71c446e99d413a2706a6bf805973aecd6fb836a0637473e3e06bccf9061abd3d645239795f01e1d100f76509c5a93efa86c0ecddef107525af299a61d69b231b5ca15d481a43c6307bff67eb6d7f7eb646da53801a068158d7c88b6ee4cda389a114b85d2c4b8e6ffffea34ec24b48b5920e6c869befc18e3dfb8a0116477dea625866898d11062f6d164c00e788a9b2700139}
\pessHexLine{d6908b0dda90ed6493cd9cc150086c7fd98025f9119dcf6a8d7c5382ea7ddbe20b73b7e5b6514ded39dbc92cea389e67f0b27774845aee11558659a12660ff8b27abde62aa541974419f1577470a62e22acf31755449ab8cc21879cdab3baf2eed679364a28e8484b11ec74431a4d05b9971a4c782e55548b20cce4c00fdc6d281d3f6096608372932fbf8171f663e7e671fff5e43de8ce65c10ce34cf5d4f6c}
\pessHexLine{8d9cbda0df51c49c0c16ab6e065cd50543cb55853a59898c0d45298966bcfbc5ece687fbd07d829241468b914c3bbc19ac0b27b39b1f97851fedeedc2a7663c4f8a7c47a78dd68b153e4f25e73f7b893bdeec40365b6da4dfddc80abacececae43f4adf529c9860dc4b3b22e3098467db2a672b251859bcdd6553829cead965cd8fa2d4f28df62b0e6ca0801f08abeeec1538cc5e95545dfe2b307b35f3fe0cc}
\pessHexLine{ecdd6f9ad730fa6f20604506a1da6888f73cb573dccc294a739c32c7645d041bc9c65965d0b01c86f63677a76a337cc1e45644fd152be6f62d33f63255a2042867010b14271bd2741b5fc0d4d3b38a0a57e75a04ba8ad1a652d69d06bb964b8d87a6c1e3391571530853b8c4fe41d5c9d8276f225325583fbaaa8ff42dd30aa409898d3d102f60a22f17347088879d9beb8e7ded6ee219bbb74129990eb29572}
\pessHexLine{9d3a1492ae9e6b93a7aa58385b4d127fc80aec7e1274fde1a46617217636d95588ca861714e51dfaf3ebcf3d0a907c0b11aa025654a8f82a49428e3e9510042a6cd15e576788a7b9ca6c8b198b2a415e71381a7806daac18fffab87f40a73264c3e160bb1b6d3d407407377294b26ed461ef6c41fcffbca93ca8dc9749ed457de71c69238d1f4da360ddb8d56f77aa3fc1bea7772ab74f56dbc63a526563d537}
\pessHexLine{49a03eee2d916d8218db784d0173efea30c68af690202e45fb8a0037b1eddcde32826b491a151240d2ebae93a859c27d0c99b4f5555331e2b7a44503e799ac5f51c26043689bdca5950a73c05f955d9e1075ee9b53da87ed2cf09f423e8fcbc09937559b9b9479a2a28b9b72b8b5554999b37e8b4359e01fb2956bdc6792862afb7c951181aee7904ecc945ad33383563f73a7dcd37fffb6249f4be631be03eb}
\pessHexLine{13d322df95d967ef7f027be9f86bd743b781dbc2ff9feca9332ae1dc9e6f2dcb75638e3706f1d3e0718b4a57aa737171ab263f786c3b304e318fa802b0a67b816e15cf7de408cd2e8a7602433b6ac530d0c0ff32b4187aa2b563eb3e46fe468a5e30d5ed587add44325ded18a7aa5ff453bb978df7c6bd384238b448d477f3fff7ff00504b03041400000008000000210095f6ba818d06000043130000270000}
\pessHexLine{00416e616c797369732f515241434d506879736963616c4d61726b65724275646765742e6c65616ebd585f6fdb36107ff7a7e00a0c90ac548dddb42b826540e67448d776c8e22d7928528196189b88442a1415d77e1a863d6c1f60cf7d19b0ed6be593ec8ea424dab1d30e285ab448441e8f77bffbdd1f9617a5549a1c0a9a2f2a5ec53f9e1e8e5e9f285652c5b2ef2517fadb3a9b32dde3f709fe444b36a2a5}
\pessHexLine{ae151bc96a8bf06b99d5395527335ab173a9ae7abd470fbf203f0b7e2955414a992f842c38cdc99c677a46a8c848cec4147e959744cf18a1a9ae617b46f34b525075c554b5d3e322cdeb8c8b2961374c2d48c558b643329e6a2e05c505be6446592a95626699642c9519533179f8a82768c1aa92a68c9c3c1f8f9d5f33303ba5b9f35d964c901587edd7488a5431cdced1607489f88e8e1955e9ec946a46bee3}
\pessHexLine{826b76386139a7e2a4f5d42a3ee137521fa629ab2a72ce4526e70065c932b34e46add54e64246ba1c1df233ee5bafb7c2ec025f8d91360942cca5ad349ce000e73b657319dc8d2385fd077c7609a9e300ae7074f76f1cf9ac0294b8f5809d0e36eaf97b106f1b16665450241f6c9ed6f7f8664ff80ecedf50589c8f0693f187c150dfbe74444221a84d1935defa0c168f5e06077377abcdb17d1533cd3eb418c}
\pessHexLine{a56205394f900c20f82df89601d8e7283d59f40810429333fcbaa18aa383c904656087bd037a10f395c8cb2f51f92e18143dee0767604c3f18f6cfc2b0bbc45a9574b4abbc0b7d5f6f7fff7b6dddbaf2619370e725ee58875a236fdfffd3d909e89d452d762fa3338bdcce8a2708d319c0f4f2f6fdbfbd5e731109e668f42b5e698b699091065f4f08920816e755ecb2e9f68fbf8800e1aab0cb555dc4264970}
\pessHexLine{63d817612f97c07d22a4a6860f0fe6b7bffef2801c7c43c605cdf3713a63407016cfe134c9ee484f1ae912090c5cf6eece48b04907c4c5e631c394276019176da42a279b803360306837969ea3af2e06902f4098a0c9c713c521a7e394960917f01792219960b204b3fd83d618c46bff200b7d0cc2582b2a2a50598b4b9923f51aa5474c54602fc61eb6a7a91453759fd9c6fbc400bb4f020425ec607e12992c}
\pessHexLine{691d98d11b2852f8f903d5460cbcb587035cc9f88d596050fa82677d04a13f7cebbbd2fe1ea733292b06a0868de2092a364a8b3a47189d0a38e62b69c4d375f16706f5667b8afecc57fd71c1083cebe3a254c69b5c277a2e2105e6c67e0731f0cf8b2b9200545814d11035276f5a6570f48250c86ed84867544c3b0f3a13f622df28904ebb28364c841559b029f5736809ee8c99c61a5a35646c6238a1e22a49}
\pessHexLine{596e8a43b052f34d753e95801e946cf6ce91081806dd0997ad4bcb308c99d08a031dafd8622507833d2c51c6e63ed263a5a224f885ba9e17a55e184227c2e1b46c19bfc52263715b86a0872b49785b7e36f801bd2b8b2d611586091184ab9236564cd4055326c113482b12c7f7a6acc1ada1fe27c4cd0b77d76a3e2a89bc48ba0bb62747171732f1787f272d50eef36786b989a14eafc2ac487959d2b9e22137}
\pessHexLine{dc94292e2fee29c3d00d2da7c04b8cd6ebb6499af6e8703557f8fd732d3ea67106b99c0ebbe07c4a8238083b06ae4063e3eeaac226273ccb3f0614d30e1c2ac10c91c9c07fbf2e5f37030ff45b687cf075fdf5f02df4df7dd04f3c1bec5461acbd5e81d16e88cde5e16e65c0ed12b797f120be8121d3015f620d2b3b1a8868d8aa7422c72636eb6db4003f13ac05456974960ac656a517613c30471dd74a3b3f}
\pessHexLine{bcddd4895aa61d77978db6773b7b0ed75c7af8134468546cec0f23b3654be35abe991d5bff8e2d47925cdbdb30fd2013f187e2d319ac4e16f842e0190bcdef86055d372d70bcafab57728a1eac3279d877bb188f72fdc8d855c43529632780077979777dbde8c4711b500c4fa372a3c22e1430549ac5a8fc80522bde68bd73de277734588be0b6bad6e8b6af2e1cb3b9c08e73e45e61f6bd174cb840f3df5c00}
\pessHexLine{9532b21bda41099e07cf3c9e3ab2c134f7caf221c8ec3bc89d0ce12572075f8c11ac3f361a93963fc10ba1d994a9d35a9cb24ad60ade57b15197580f3badf16007c76ce77922787e61d4d802e1fc833ad4024bb3cc566f53bcae1b918a4f05bc23d6a4c0602b18769299ac27b9638bdbec78e24fed5b43795d6d8a8fa942ad39cbcfd6b1720aaf5fbced235ad25697f0098f3abaa73c3e2f802c647eff7cddd6}
\pessHexLine{fc95932d13d09f255372076f94825d74658ade373bbb62d4cc111f9c4a3739b6a596d1bbfc2a697ae59167c3b812586240b6b611ae8b1722dd42cb413b0341b734586deb9abee0067d9f72341eac4fff180f33fdbbbbad4b9bdab8ed945ed7ec26a104f2ff7f949da46bfe0c8668f8b7fd7f87fe03504b030414000000080000002100a39fa4e674050000f40c00001f000000416e616c797369732f51524143}
\pessHexLine{4d506879736963616c4d61736b2e6c65616ead56cd6ee44410befb296a2f8b9d78bd3349760561b368920d01895db29988484461d463d7787ac7ee36dded9944e288105c9110c7bd20014fc01dde244f4275fb673cb393b007a224b6bbebe7abeaaafa9ae7855406068265379aebe8f5d9e0e8e5e994de63969dc9d270917afc3ea10ba992436eb4e73d7ef4005e323d03334598b38c27cc48f5818649c65260}
\pessHexLine{2201c172042353240915c139c969bb5428992a96c342aa99f6a4002e586cf81c81a95c03ce51c0624aff488f2b88c996358e9541ae496ccc8d62ea2682478f3dbbaa0b16239c1e0f87ab700fcb84dc7bb2206bd586c282294cc0063250dc4c73343c3ead21bd2e9930653ec852f8940b6e7030c68c33712ab31b2173ceb2cad60517895c1cb1a2c0e494cfa559593967e30c350c91a9787a7c8d312596c23c65}
\pessHexLine{05aa4aee9cc733a42c3a63afca1c158f872c2f325467a865a962d277860731bdea06d8d06d1d711597dc78428a58e64569ac3fd0185b379e46339285f398b3ebcf08841923331a76767bf6674de00ce3175898297c68f7bc3953dc99f305ecc3edf7bf0470f90abf4625415c795e821352d2b32661fbd0bc09d885a7b07fe00144da60017e144ba10df40278f65dbba631239cd0833eec6edad8839d66239102}
\pessHexLine{61b4f47986134d0ee960c0ef6f8b006e7ff8d97d3d857f7e752fa2f24faf114b9223a6298bfea414308283e7e0ef85b76fffe885553851213588dbb77f0641253373324fc259102c7d9ed8badb3f582b9757cc966b24dc03fc6e420896df8215416be85096d41264a9bfb3e5ef6e89edfe767fe7a32d9f5e826f76826d5ab531791e15bd54983ba551c6736a360ada6fc18820b21d628ea43651cc5402b73ffd}
\pessHexLine{d67121e0f6c7df290960fbcbf5eabb00abecada911b6f10d294e19c574fc1f418f1c86d1d8e9de9b80dae0853568118dc677422259b5804b3d958b75015725fa609720829a6457c00c61bc208d524c64962c23a125bca6790274d6c7118d09a147f82df85691c65b105e6c58a432e8d436a3a9e35377b8a946c93f94322388f459a2fde4e62b8c2d6a576d191a28ebbadc7535d908d8901f5c8e491b99b0c9a4}
\pessHexLine{2529c2d505e72474b6af6a6b73abb89e0024112849c2f7e7b0174434d7bed0e317d00be7f064bd6e62a994eda6f78bc2554b1bb9c5582b55b2076e1f804feccec387f5a6b123da37aac40a7d009869ea8609a347d80b560b6a3aa66cb728a8a057b330ee0404a45729d3ecb72d3c86671f3f074dc404dd6cae34b2cd5d254d18ad78f551415daa3751869dec86f5d3a538fcb2a89e76886821e3703ab6b6a9e8}
\pessHexLine{d6724c7449a3f7fd52eccfba83ab49f9ff5b3995bdc2aade79964e6c689268c84c34f8fc244a50481a2a3ed39aa722a79e8632b0ade35b66e119bed3dd41c4781ad625b1714228dbf9f7cd049851bfb565b5695a5739e9db895c44fd7a40bfa99745b5bcd356cc9b888223ab6dc525eeb0a5c86eea91b211677580a32a05368344cda5e35032556a9a0babd8da2ab286ab52b201855da1518613b3baa2783a35}
\pessHexLine{6173243587a6254d6e3bc23b3c5b93c3de9671b703b01cf1b4472bcbef8a2a3c8fae22a6c3cb84bcadcd046399a06aa8c3d746f104414e26c4fb2428d05ea90ac8244c3968c3526c00f81ae229c6b3659bb665b5b0e82824459711c729a2dd6276cbd0dd66a0f2e6c0177087db562b7506557e6213016d88c10aae1a8f53f2fd8a79ce2b4f77bbd8c88fe4e9d8aeea0e3f42750af5fafd109c91e5a159faacad}
\pessHexLine{f82dcd32ba616c2d824dfe965c9c5255bf63aba95b2e0c9de7822ca5cddc1cacf266eda3d93d59dd25e35d0e65356bf6fb5dda1c7445d246646f396eab806db5372a275605279cee63341ae877e528aabb8086280a5d54f5ad208aa8cbc3c1926d3f198527dd2f4bba007fffd550f832670b9759cbcc2b026dce96db1e12e3d3dfdd77ff7f01504b030414000000080000002100b4ee83dd67070000c6140000}
\pessHexLine{26000000416e616c797369732f515241434d506879736963616c4d6561737572656d656e742e6c65616ec5585f6fdb46127fe7a798f689aa552656d1a270eb0324c74152b8ae6b39092e864bacc8a1b40eb94b2d978a94a736e843fa010ed7b7bef4a1fd1cfd26fe2437bb4b4aa4282b290e870be0881acecedfdfccce8867b9541a8682a5ab8217c1f797c3936f2f66f41cb1f4825e15676c254bedf17d8c8f}
\pessHexLine{b8c24873298afd7c9758a0f6bc079f7e045733840c59512a8ca1d04c23f0022299e5a5264aa264060c262913af40e194171a55004f35a85214a067e8e50a73a698510b4cc430917a46ac49ea4c8129c92c2091ca7043c1b23c25c1a2cc26a84026a06429e2a2efd15b01658185e343739e0e4db8de9843e2cccb44e1bc4411ade84d5a6622804f1f78826558e42c42b8381d8fdb0e8fca784a1ecb9c54b817d6}
\pessHexLine{6892f87dc9842eb32159c51362b52657c48b866715e92445264eb88a4a32aba23d6131cb988a2bf19540314df1544432e662da226e9db6b41752bd72b657d4b12c55b4cd7ac1e218e3d32546a5b1c9e97bc1452c5f9fb03cc7f8822fa46e51aed824a5883e4251e0309d4ac5f52cbb6239c218998a665bc22ee88d72e7af78f40a75d124b923b551e765868a47639b504590b226179e90c2e5cba8a63c5a1478}
\pessHexLine{04b850e63694195b3e21497a828ce40fbe7868fe6d315c62f4087302d297e61d618c2f0c345349c9042e08a8828265f13a7a0ebe8023b8fbf95f3dfa78cc855e917ffe88ebe7188120e2b107353d90c9e9bce40bf08900fee007d1ebc1dd6f7f386e7a4be47ef5454bf32529058470fc0f5049dafa72f7db9fdebda6452c3f7f09fe902cba22b53db8ae0d1bdec0f5b91498e57a65be1cc139be4425c12f5c7c}
\pessHexLine{590ec3ca6832ec9ce94060289370aa61cd11e6b270fa174c711b693f0545c2cea8445d2cfc791d95eb4ac3fcc673660aa91dac3f16776f7ffcd838e4a7418a62aa6707aa7ae87598e3bbb73fb5991f1c3edcc9f6d6b1a97d6c59ad3a92335428f415cf90425f80310afccf3ef1cdc3c1a0d73d3baccf1a2c0fe358615190c347c7f31e9838184bcd7f6fc1c938ec8af8a616f18da4ccd40dc1b5d9fda2c08f64}
\pessHexLine{ced1d9d973d61a672abb9dd19f77359ed71a6d0b1adbfe76498d3588a8056aa3ac73e4b23e42e8e11a87134c3913cf04a77e9a059755430623b9818409c938823a4770f7cbefb04e2ac12c63a9793f87af61f0c38ebcf7bc8e1de31da6af7b47e0bad54e075ee10ae31d87dd91209553d39fbf2badfb30ef9c2f54549fbe3579a272e00bb46db8d2ba3f553bf2523f7513648aea5e53598532e365e7e4d3fadc}
\pessHexLine{5391dfeb0bd64c8595fb826eebc2b10265ac913f733151e9befb91aedebb77ef203d38507d7afe1ae6bd46c5d765bd2385370d699a645d9a4b16e33162ec54b62ab85da8f47554758e6e84142e5af9b8222de953c2267df037f8bf291c9a6ae402554bf1a5a3adfe3b5540a56e3a6ccc17618a214d1d0904416f37d1160e05aa635f2ad91ae33446e8334c48ee3f8f8e6b23af184fff76688896db1b7f9c135e}
\pessHexLine{144bcf484dd38984191851e78a7861eca80e15649c193adcd751c35952dd0deeb35658eb3eb84969fc7f88f087fae675c696272c5d606b6a5903a5413b5576e26d929e93e0982ef26a8cfb56c665cad448d16d3e3b63afdd0835a299a13d4b9957cd81cbe977324e5256d8f1730760a675d45f9094c7299b5213f01f4bf59a06c97144436734eb5e83f0d7bfa1766733320e1bf1ae90d355b8c1278108e3133b}
\pessHexLine{37bf0f924d99cdfed9346977a63a062cb68a97c574cd6e9a6543fbdf078b2620741ad5740bd672aa58b6e9b6ee34ed29b1e7c59854fbc626304b7381da2c99a1d2cc0a6e224b51c31b7aa49334b18e18ed566670738749f4beca34e507cbe0b012131b31cb6060097e55eb8febd5a6326453517130a0bf43d0aa4478131cf6fd87fd3701a5a0ef1b2124a6ef3e076e7035d7b8cc6850df774dd0c0ea7111a565}
\pessHexLine{8c554488402b965498ad6312ba2d8be2b0152517cd63b0e832de4c56e4ca8c2d104ecd579a9671a937f10971fefe10adf3da2359a548641a6fe925ba7a0dd7a737e621495d02cda63ab26baa7fbbd906c676a3dda4cfb7b8e805b4bdda41d977db2bda19b0830e0216618f6e4e79ff7b124a6259737f3c9114cd5b3a490b14f8d427a6bc8a95d935defd0a3e5a238a559679eb68db1d3b742b78c3052b7fe3dc}
\pessHexLine{0e001b33e096d2404e118e9ed940bab9c994271197a60e0878061c3d62b5a120ee508ad096471d97ca329a0748174d9995cb44684add21d445614da6b0da7a0b13d3d976d9bc74ee5707dd401416eb39b2c9dfa38d2b747ccd6c1930bd2761f7b2dc3acc28d786c6db313ffea0809b4cee2a88cd4e58a7d65d946105e6e6b65a5fa194bdc143eaaa0703d3784d7b31b8be6727b62b73b3502b3fee014fcbcb7d}
\pessHexLine{f8313ddaa2c3d571c1b31ca4485770dd14d16f00b5bfdd229c782bbadfe9f4fd561cfad55d6eaa389262aae0739795eae7a8ba655b77ecb24e725099f558f54cecccd5eb7fe7c2e3bfa40bdbd697c5b6b05b82fb69c2b2550ed8edd2c0f9c362122c18a1efd0616fb2b25da715eb9baf0097d4c8d619c898db103660aba598f33135bb98fada3a7195ab61fe1e5fad055b71d997496d7fbc319e6fd9b22bb96d}
\pessHexLine{b9fdf5d97edb55cf43119bbffb7f5ffb0f504b0304140000000800000021006e152349d4050000b90f000023000000416e616c797369732f515241434d506879736963616c4f726967696e616c2e6c65616ebd575f6fdb36107fd7a7b8f565d2aaaab5370c43500f88db3429d03f591260408b56a065da222a51324939f68a01c1560ce9e306ec71e81e0a6c03fa29fa51fc49762445c976ec34d9c3e22496c4}
\pessHexLine{bbe3ddef7ebc3bb1bc2c84825d4eb2b96432faee68f7dee3c314af1392edcd68522956708f6d127bc8151d53f154b031c385ef0bf1caf36edffa0cee15282e99d604fc552985a21602c9c69c0e81f02130ab8fdf65a5640427289753222b41879e247999e945092336438d940a1ac1539ecd8dc18ccc8b4a81a0b2a84442816459714a7842251041a12482e4545181766fddf638dec892a0dce1def1f16a94fd}
\pessHexLine{6a38a6ca2b4acae1603e106cd8c40df7299774371ba3fb2acd1f915330aa8d80d585078c334577073463841f16d99c17392399b579484a2a1e17c32a23c2aa1f1b0c0e05c5c8dabd6a388f95a812851878bce00922592932c828489a985448aae2a2341a39991d5022d4801225a1fbf51dfdb326704493fbb454297ca3d7bc2911cc98f305c2c7f8186422884a52d881c59bdf61f1cb6ffa3b58129cd8a5009e}
\pessHexLine{3fa1cfa82860f2027c820f1f31a970e57d007e5ae2fde46ef7258932cac72a0dbcac406c81178a18576ee48b9fce6e40ef5b284ddc8f8c184c2ec8e17269e47c83550d9c052bd28b3abd132011027f7197ccede26bd120ea449d0b32e2824cd7f34ac1a64451cdad42d01cc539cd4b358fadbbf0bab230fc88c1d6b156015ed498e06a0f06730f2029b834292c04de21c77195e2953885e7342c8bd3f8075478}
\pessHexLine{0144418a8fe98c240a7cf42ece306fa3788c905ba3111e22980401ca79433a82a140fef97d978e1d68b9e33fb509f79f215e4667a787c633e4a6ccf16868effc9464533c1e881da41876d77c3a56eca196588f7962958d977a270aeba4d17083c6d3c942dff31c84dadf58963459761a8d01f826947563d631e807112e20eda1678fcb09662edb554afb16b9bab0bc731f16e77f19c30f181e844f583782e883}
\pessHexLine{af58de46a4e9b9b378f347f0853f31df2f7dbfd33157b7bfba8380fab67e38735a3e68925e0c14611c16effe46fa87190d07240b0d20a14cb17252a942ac6a8b77ff68959544d4698a2f4f404aa614f6b40cdec72551a9bc3419b8994b08380f701f40bf6a2ea2a386847b0d09d1fb1af82ba439dcc3602c2ff3bab6a173b2c0c81cd497e5216869623b428c95bcca942348d722ff252cdebe07592558d731b1}
\pessHexLine{6ea72d361d6f1c1bfcc5f9d96c1e7efce0cfe65167f1f64ffceaea55bdf22b5b9c9febe7a16f6a09b01d77787aed6af7e2aaae918e435773283aa56c9ce2299705326e360f7a778235ca7ec250c3d90bfd4377dd4854dc907985d2c12739edac6e363aa906c6b515de076bc437bcdc37a9b769cc7453b81201ccd6a38a234363538ddb7ab1bd32748265baee63f6f631479b03684f4aad1febcf7fdbb71b18ba}
\pessHexLine{9b86be75f8697ae66bde348b295ee17800bc69adbaede0782029ae285dda600a37a10377a1fb9207f648716cebf735783b705c17bc29346a3dd0eea7dc886108750929f58a71ee093e8fca8cf025ad5abc29f7ae7395d12b3a8f265a1711b577767a9bd288d3cf75dc001b33e954fd66d3a62345f59c57d6dc9775be0773244a5e1278be55e7055452ef62ad8f98d66d8a850e21c616ab84a6802d1635427a3a}
\pessHexLine{6bc3f51b08d7bd6e6482f5f3b24e754772dbc41dde25d22246cec76de5be1e9696bedb59f7bfc10afb966d6e1077f4d9c06d5d62ae89ae7e17b86586fab299886144f4606467f4242d241ea7011d616a57df12cc2b8199dc5de26b1f5d9bf0537417fa45c58708479b413cecede3369106a5c5f9cf7002f52882a711ff878dec89e90beeae9d28b4dad9b50ff4cdce5d7d98c3da0466c861bc1dafb5a9a74e42}
\pessHexLine{9bc6d50cb4fe6ded9657df72c5988e17bb267cfc601d7940c451c5a329c9d8107567f3a50678bdd02eed83573565fba57f02dcb6b6bd5989531357c0033d67f24d43190907f5e8451d9cb12625208b52b9227a12f6c35485e9203ca855b61e898a33646e8e3d62b0dc945a0b239b31dd640ecc456c0f4e5bc036c4691b0de543fdb7fd75f55f504b030414000000080000002100c66a1958dd050000b80f0000}
\pessHexLine{20000000416e616c797369732f515241434d506879736963616c506f7274732e6c65616edd57cd6e1b3710beef534c0214dd8d958da5e410187501c54ee10289a3584603c470046a979208ef922b922bd9490ba44611e45814287accb57d82dedb37d19374865cc9ab3f03297aaa0c4b14e787b3df7c334389bc50da425bb2ecca0813bf3c691f3cef8c709db0ec449556c861103cb87f07ba6551645760471c}
\pessHexLine{462c1bc08465226556e92f0d0c54a941c8a2b40652a179625173a0550e294f54ca354c71d7c4c1295a97d2f00c55780a4ce7c032a3d0a301065659963560202e797a7f2a523bf24e63b8ff20902ce7a6600987ced36e7739d027653ae436500597e0059a174ce309af944edb5ad851cead483a5a0d35cbe165c9a42df37636846f841496b7fb3c134c76547625552e58e67dbd123255d30356143ced8889b24b}
\pessHexLine{3ba7ac9f71035dce74327a7ac913444b49e8b0826baf772a920b6e8d77765ce65c8ba4cbf222e3fa841b042d417be7b89de0d2cc03eb3ad181d049296c20954c548e38d07960103a3c2630dcf654e14eccd9e5110661fb9c61025a0f77e9b5a270c293435e20a28f49b6fe78076ac2351b7238e4981f444639d44ef1618220e503d09ca51de2cabb31ecc1eca75f7f8050fa5504e1d4e0f29930b6fa9e2e246f}
\pessHexLine{71d5e596886400d5d228007c8525ee23f8f008661f7e8127c27ec71308895acf99be200429ff640063781b45a8fe44a90cfefe6dae8ca7efa3af8c5b98e212b6d9563a87cb3a07c84b8c7b6f7f8a418ef7f6c79137780be1ee9e0b2c8226b4e061658e7c2f315be8e330264ec71c77a044691856b2c3585d443132f199e91fc26ec3c719abc131b3186d4d6f8ab48c62ab48f005b4de4c4d9c7139b4a328f268}
\pessHexLine{fbba5905fcec98bfe65ac1f89cb037560b7c06351860aab152527eb9251f1ef1db7202e104f75e3f5788d8ed5027ac201012a5b56722f20761db85b09bb32ceb26239e96198fa78b649315231b96a6d8050cfa34203f2373ee408b4c6ceb7c5ec26ce5f1c3f01112fbdec618ee61cc11055ef94bc5904240a785cf62382825f460ff6b584a19f3a0ce9f6123635dfc77ce96eca63089d16d636533acce7d5c65}
\pessHexLine{bee1d2b245a9b93bd7daa6d0ac14ced1cda2382b26cb39974b4f27660e984ca95f73782717f55b6cc83465ff856f1b616d8fd22f060858934600924fe51cbfb580678603b6286c1313a685eb5161067ab91f8ce7dcbba1704d9d3a35ca3fbe47c8671f3f42b6b3a31bb8fe8ac8181aca29cac7f8bdf526ccaa52d9d1373593299c021885652ef0bb7276fdfe2ee57383f69a723abbfe7159f901a2bf49eddaab}
\pessHexLine{e9dbd4da4872a746adb3ed193f4f0bc142a7d1db35963046b9d35c77f16c1e3dd545e5e24095d2a203673e5e3339d96aa2fd61eb269ac98bb995bd89f585a6797d7bc0b5d419ce53ea35eb6323a637ec0a4e811c2dc1bb8c62b421517850543b6854e3eabc4f85a22ac9cdd6185d655477444dd20fe6aebb4e845b12754bb85bceab7ab7bb51854bfd78bdcc10c94551195f52f59eefe421116187521b012dab}
\pessHexLine{1e5f6534f4d728f0191011d6e2286ea1475791b73adbad3c55745af3d4749e02bc09d9facc113228b4985013c18095e6b97bd61e5dcdfeed656069f0f8392508b67942fc2840049dacdec7c2ad4daf768bf8d65f4a2bc104c425d262dff982dad839a6279075356aeb7a900501b33867fa251e78e62b48e0e04bcb442099ce6f1aefcac562c5752dee201032c94ad4a1aee77a5bb0846635592164150cc46372}
\pessHexLine{b2875969eef7b16e9311b0b8b51114473ea2efb84a27a93621ac9b8555e9038b684edd00424f53af86cde5eff9e4bd87a306a3e900fd2b1a4309339c6ef2536c0230fbf4fb45a3ff7d7ff6e90f94fdf5278232e17044da9e9d3dbafffb581758c0050c1811b8ef6232222f4049fc39714615143b598f8f7b5697bc8137f79edb69a4374b8cc1a2c639e0b83c5a75e2617032c274554ce835bc4ee3d6f356906a}
\pessHexLine{90b373e74d4fe16cf6e1e74561f85de67e3c254a0e755b0f97f840e2520e5496d68bd66da78bd03639592f00ca4b8ffea2bad7d56a58847914b7e26683de6f3e5be79f952b82653d558493032c5dacfeabac2c1cfe9f33107099d2fff69fbaff00504b0304140000000800000021008e16b4a4b60600009210000026000000416e616c797369732f515241434d506879736963616c506f7274734c61796f7574}
\pessHexLine{2e6c65616ead575b6fdb36147ed7af38eb93b4b86aea75c39035039cf492b55d908bd7042d528392288b8b44ca2415cb280a74c150746fc3803df7650fdbdfca2fd92129597662677b688b58d2e1b9f33be790ac2885d430e0249f29a6c2c3a3c1ee8f0719bec7247fc2689e288fddc67320c55892e276a6634da4f6bc7b77bf8001448c1339839ccc44a521151238d1ec8282a4694e63cd0457210c330a0525}
\pessHexLine{aa923481342763c88802e22534418d1a89532629109e00c973103aa31252eb30105c8805376cbc61d599313626a5f2681dd3d219462194a991a32449c2f818446a884c429c0945394a263a4377eedef33829a82a494ce1e0f1f1f172803b5532a6da13258ab805494b625c3fac08d7553128ca9ca5c6730caf253aa625d26e4e09df6532ae986e697b2421059149a3be51c8c7397dcc6361dd5e245e93b6b413}
\pessHexLine{21cf9def0df5585432bece7a8049a0c9e39ac695f1c9d93b613c11d35d529634396017422f518624caa98247942b3ac8c74262a68b2129291c5322e3ec9ab2035c914e7ec8e273aad522c989b44eed5705952c3e26983a2a8fa8b22e2b8fe3ce8aa2acb4310dca21c653548f44695359907a0f35e98812d4dfff66d3fcbbc67044e34788820cbe356b5e29d905220572819b098c2b4d38260b1f9aeebc049fc3}
\pessHexLine{165cfdfa67808f278ceb19c6e7ef30fd92c6c091b8ed414b0f45fa7852b10bf091007eff0d0f02b8faf4b7e3c65524f79a0f2dcc475a7118c1f6f720d37ce9e3ead33f9e774124b381fa394834ff8229ed5cf127ad53aff7e92b2a054cce3c170017daa1ea0ebfba7c7fc7e8f3f330a77cacb30dd9bc04379893abcb5f9699efdddf5cc976e9d8e46d6c456b3a16589b94eb212b2846aec03805fe575ffae665}
\pessHexLine{a31fdc941db4b2064a83249154290c786b7b1280c983f1d4fc5c82d371ffa68a67ad8a670277a6adc717aeebdcaa0afc58948c3a3f03e7ad09a6f1db39fdf54d8bfbad45db018e1198421e117e1ec6a2e2da18bb2172d48a201098a68388e68cf09f38c3ee548447748cbb8d7dcd685e4042843ab6a0dd23b8faed2f986f2af8aa300d710b26f010fa6f56ec7bb0882ad3a310461fdf03c1df8f906f6cc81ebe}
\pessHexLine{3f8449b0b62e6252eebf027f809243c43c22b0ad8ac119a251705a947a663eb6a0c1a6af5c719312064dc56055ec131d723a12e968ac61ce312a85b2e04f680a317644f9c40c00bf46753f70ac7cbb719360f9d329f5ebf07eaf0efbcd6ff75c7c33ef7ef7819f484849ae68d05b24f703e70376ce7367c9d43fce985d9160eeb0db8db1c81b67fc14e7206d40b3b50dd10cddc9080eb6e728e6bad7232c01ae}
\pessHexLine{ccd69b2db53b875bd4ee8cc15e2b0820a7f0faeac3efd819696dca6694b4c2bdeb00b353cafa81d0386bcd1eae303b696c5a28ff1f5b67769dd624c68e8cbb558ae928a723f3c0e8332ca56806098d598230f03b0588ad097632df6d3f8a2993238b4d8c36687d1c1a27b41d05a308cb04a7b7db4c834bcbdd7222e64c3c1d8aba043a796862b20efbee4ce186cc89494f1792b2b201eeaf9604bffcff8c6b68}
\pessHexLine{2032f71915cd3de932bbd69f36c7154f459e5c97fbace9b791e032cef1667904fda00973e842c8d13362dcf2e7480e795544d86646f8ff791096522415daebd623a61b49bd5e1237a893f557f3605c0b3c37581e401fad8c70f605adabd16a8338581de8e7ed3840f58deced111096af0fe270c1bda87bd5e185adb6e5d1307752ad75329ff7e51bde399c2e4845174eedca246a44849d42ddb289c4bae0e0e1}
\pessHexLine{93f98a0ac238237c4c2d3c1ae0d9f6f41d88828e49d3d7f04cb4a6b3fa9877d81122ffcc4d365add60dd65e0040f8ff0f6b4992aefe0ad71eb149f5377d27987e95feac0354c0397463b250c375c7df8034e4d373681b5041789ef3a78476a989d8aac9d833d307c8d4ad2aac2976dfb956d22a35bac91541b92c996e53214374860cbaa6dee47cdb9e314a63035a7215cb3f72557897138c58333ed6cf61a93}
\pessHexLine{c89632a96cd5d5f841b41da6f8857a9390d6ae0198fe916df6e2d0ca9f059045c8ccf8cf0bed0707344a122ca88c5a82ed657bf358087aeede6cc9c5a11147b8f3b11cc8b1b397a227190d3af1a76ddc46dabe38e125298577b4c66683d40c430bd5ac28da0e3cb763ce6126fb7bf0b4ed5bc81d050d4e7e7667399b5234bd9c5c7f19c1cbe3d8546a0732bf9be80ed6e648e50e4e38788266236c6d38750e22}
\pessHexLine{e6745e9be3da32acfbe6d4d594d2dcfac2413e303fe6cf5b7f4d79f0c05e53709b3cbc800a490b285d74a374cde1c7f9b4949255c1848a8daddbc649d3c44ef0e2ac1658ebc0c410f6e76051789907c1f319bc5ecab0d5d45b34d8eb72da5b50deb357203cf7d251ca47c5794f0b7b0a3ff33cca13f3b7fe0efd2f504b030414000000080000002100a84ecfdfc1060000e811000026000000416e616c797369}
\pessHexLine{732f515241434d506879736963616c5072657061726174696f6e2e6c65616eb558cd6e1b4712bef3292a390d637a6271b1c0c280169064094ae0188ea48d81180ed19a29723a9ee91ef6f450a4160b2c76f7920758ec31971c9227c87df3267a927cfd33e450a4ac00416c48e25457577f5df5d5cf5056b536968e9428578d6cd22f2f8e4ebe785de07326cacb52663c187cfaf423ba2a98585969986ac3b530}
\pessHexLine{9c53638565d28a2c169bc2cb6eb479dfd42263322c4a79cb4d58d5ad81a9b6818a5454b1685aa72eaaba94539c65a556236a6bb29a84225e429e494b0d979c596d60ae14d75c4a354be9e9a703252a0ee7bc3ebdbc8cb023b081ae59d197ad50b6ad8efa2774c2a0b9253a2959a81369b216a7767bd5ace428db36ea164e55a673e0d912be59dfbf3b4ae439e7a74bcedafe7197de215bb6df4895eb9b1351d7}
\pessHexLine{9cbf960b6db724e7a25cc0997dd195b82e217ac1aae1a372a68db44575256a0ef65ee39309fa972c4c5674b7eb2d5cc9ec3ddba62fbae04c2fd8acfab253e3e3d5177d85e8e6887fbe7358441a2f7a2e725109930f9486bfaabab50e35e29a39770c1ab6135d7bcf5462790e9cf69a05108dfffcccfdbba700702fb8b605fdc5ad0d6a23178e83a5065b412c305265ee51c0e7978e9ec7d27ec519258a9ed3dd}
\pessHexLine{7ffe3bc49f33a9ecaa664ae29a82f070409d3cd5d3d3792b17944040c9f81b351cd2ddf73f066dac423c8a0f56bb8769ab6842877f25332db71eeebeff6930580823fd95ff3e0f18fe416f5ff1d76c34cddf6d569392a7968c9c15166a2f656303de242f29376489cb921499ee1e49e1cccde9eebb1fc8611c041f286d03ad3f3eca73f3b103e218e11eb86928993f3f9c0fa9775634bfb3fd5adae6ee5ffff4}
\pessHexLine{163cb6b46435b3c513bf2d3eec9e9ae95af266e3f8d92709803f3918eeaaba54f15a1de336b9e3e0fa0b47143b7b859a7567ecc9d51496724a6e640ea69821fdf23f3ad6baecc5e2ed2badb8aaed8a92dfe49ee1bb75d01e76463f9a0d73de2040ce3a2597fee9bed921ecf6b61425f4b1e022da3bc385da451d30dccab6fb37bbdf534dc7911c3beeb2b2e2ce5f992ed8a0945f41061a3720d5fb9d0da15e77}
\pessHexLine{5bbed5488d57585ab02f93a1783dec2d8ae779be228cbbe4e2a9366bf3756c37c75ebacf5ef0261c54045af4ed17f35df4785c5b4fcc9324d2e8c99ff6d0d0b46aeb9e5d17f94c492b7d0bcbf7415a13bde3e816a83e60246a4d1d243a1e0c7620947ae6eedfc178833a7e568a19b23b39d3e606d5f33243b7ca0a172bc7669729bb37e9fcd8d9f9bc7f9d9762a55bfb81987df042bb5e6314e6ee20ffd0994e}
\pessHexLine{7aade004051f87a759a17503c2603ac85fc899635ded310cefc93c24040933c7533f73ac2785c048d4f8ac6cf36eaad80c070090fa0d52a194341c314935708a65b8bcc832dd2a1c049e111ae14d214ba7698554ae915f6bd48bb551a1729aba30dc60ea69fcd491f3343697135db615dac31229b7099f6b2fbd2884be5202c72d3e8289d169c3b45955152dd383b89cbbe5653af68224a9fdcc706678deb2ca}
\pessHexLine{56f1ac4d38f2748c9f03b2a665ba4d0f46c9b3d16d3a1e0e4789330233a3f0771c3a9473a8ae70e13fa6ec452f2377ab2def4ca4fad6b5f905d373dc0b1db655beeba79fad17926d773ec8ceaefba1ccb9764dd72b5804bd816c492b2a387af202114830814c913cb1eca37b7ff7ef5d218c74f1c0de42004c237376fb2fd6f119a607f0f3e15ab4ea443eb284a4513373646694b8be7feb92e1d6ad432d60f2}
\pessHexLine{762bbdcfee385d20a5766c07f163f67d949d66ff1c24eefd63c6f70f183f621a86a3495e8a0cc3a2d179ca4bdb594937414d366beb4fde85c9d75fe011e07a0c987b2f60940248f0d121d8b73ff9c08d0f02b4e1234adef5f1087ad4f438eaef5deecf7c5e3700e81728e4289a0432aad0254a7e7c1b9ab6e0ebd4e02565144b96ab2fa84d6e6aa633d432c9662042fe7133a25c1ad8106e8871ef50b0e4ca0f}
\pessHexLine{fb41dc7413f9fae5ca17a32ee51eea5a139e4fb8ba46ed0cd9171a1dad5b3b1d461779253f2ddf4bc747f2306e878f8deb0bbd8ad5df89a28ec124d6b43044c4a6e6bbd97a14186ef21a6f37e58a3af8133d9d5402656ab20daf47aec781feffe7ae5a78d4bfa754f42afa45bf90c7243c770b9e4b287794f8e8bcf4b0278d7b9ffe10588c0afdc921cc74be2ff8dfe335a95dd10f35df4b1a59d5a01e9cf6f6}
\pessHexLine{16c5dacfc2236979e23ac43b1296cebd5e48e9f3e00f73436fff06ba08b34a9d7f27b5bba459703eba1f4fefffd19e10826308cb04c04711da342c747cec22e755b607bd60346edb3f626e28fc80d3b607c1d10ea1d7c4c99cd1ee45e3b7f267db3ae6fb8d0ffd170e577053d9fb2e01b5d1679f7bfdd85c1cffbbb0b9cc7e85a270ffe86ee24aae57a42b9e89e170af7280b84fdb4dd90356b9fbd9f795c8af}
\pessHexLine{504b03041400000008000000210029bc4427e6040000790c000022000000416e616c797369732f515241434d506879736963616c50726f6772616d2e6c65616e9d56cd6edc3610beeb29a637c9d9284e815edc3a40ba71600369e0d83160d430165c69b4cb8d443194a8f53a09d04351e4581428d037e9bd8f9227e90c2969ff53a3360c8b9cff6fe623290b5d9a1a9e2b912f2a59c56f2e9e0f7f3a9fd27722}
\pessHexLine{f25359d5a55904c193c7dfc099aad16883b5a865a940a814b4918954132833a8a70895281044a1739991b5d392aaaa8d4ddc774edee2e02d29d6f3120c66393a4105b6425064d02024d22456d6157008c8c518f31c29924853fa6770424ed0c4f0f849a0285ca54582707e7279b99ef98f369d601d941a15bcb142d5b678be9658bb796e500bb3b635cc51a8a14fa3db3b15a92884490355aaa42cb4adc538a7}
\pessHexLine{827d014185f5a8d4ce4921ee4e51987a8c828a78fadd21ff6c285c60f202753d05960641238c74ee3e5cc311bc5d68fc04372fa5aae90bae6fe1e6052632658d93f7bcfe3027b52fbffef929083cb8d61004a69c1851bc128bd2d610769e22085bed08e653341800b8861fc1357cf9ed0f78ed60ff194d79d137247e554e18449893b65433527e6995179da9192b51a7d80dc933692ae78ebe45cd8e68e14278}
\pessHexLine{c9318487834ce41546c16acb56f35d42106ab25eafe51ae664996206959c2808ef38580447e458c72ed05d147feb35daa182b021a54b9a5474aadd271951963b4b3656c11c422cc6987aedd67913c197cf7fb52b1f8526e1ddff0891e56272f1c03044a7d260d11534c2f75b0175dc55db10c8f714eb7c2a2a76e8816f18a2f1825b6415de114cf459c94213b5f205dcb4d6837d708c92d21856e87bcf933f12}
\pessHexLine{5ae78b411f6e404e8126e9771dfbee0f744c2313e3fb91ccb2c1b2506f082370f2db20280be2d7e66c4bd597ce28efaedbe1cf456bcee0652e356dbae1f8af9ad972f0b5e67cb5e83edc8083f9caf7174881e9c0a9e187ef9fb9144622cf57c81e66a599d391026391bc731fcb1962627615fb91130973ec6ce5345dd159fda6b01f21d6ee5843387e066d18bf2f5583a6c2f3a5b88beee58c8f9f221279a0bd}
\pessHexLine{60395e4ed0ce4e4b3aab5ed1a90c6152a64859bac54aaad1660b9921ac1b67659ee6840491c242a9bd6f2e750b1b12da089a1562f8a06e40aec8fb9592b5300bf61f4e333ef23eff02cda0f7c4e372452c734d0ba7e3a5461fc3a974103121c35977741e39331d77a56ee517ae5d7b430662460ede61ddf1318263e7043875ce794d1875133ceb27782ae8903d7103bf1392637003b73a13573df95b6f9daf9e}
\pessHexLine{0f8463e3d609f5922e59ed16fffc0d78c74108b9666367bcb9d3779fb1df9275ac658155dce0ae55b461e67073c2ccf0da5b988df00e135b536223ff1b0448cf8cf5bbc2cd5c321566c2248231dc43d1f7698b22b4bd4d89bd64d831ecf73b9851f824b04145973cddb09c469b4258ea6a2709dcd8b3947c69228baf802dc39d2752fb12a2db2f768186253d9f124f55d863c3a7d8709f5d14c5952dba8b52a4}
\pessHexLine{94b97d40d6db395bfa3d84c3ce5f47495a8c36fbb2c1a070274fb600214bef9c5f0fb3474fa383ecd1ec604c7fe1fda322eac75aaab46df50ce6b29eba5671f7b849eed8bfd98a37f0716e9d6e6593846ce5940c5c823ca1db260c0b27c9473c0da45f73b9ed5a4e6f9df5ca4dd39b24f4c05d3a50325f5a2f45bc62d132374a855ed6ab0f016a983bedec26a8be9776cf19740caf6d81f450bf64319a0bac4a}
\pessHexLine{6b12ac62ff7f48d75205b303dba3ca18389f836547070f7042d971e63e6f82c57377dfd3fc5f504b03041400000008000000210087eb560c69060000870f00002b000000416e616c797369732f515241434d506879736963616c50726f6772616d457865637574696f6e2e6c65616e95575f6fdb36107fd7a7b8f5496a5ca50e8661c8d60176da2203fa27b3330c48901ab474b6d948a44252768ca240311445}
\pessHexLine{f6360cd863d19701dd3ec1def751fc497624255976b2b40b92483c1eefefefee289e175219e809962d35d7f10f83dec1d3a319bd272c7b8a4c970a731426e0b7310e4a7120b50982dd7b5fc0008b8c2508668630912a470505aa7b8627e7688065995c3041fb0b6e6635d382a9b4035ccc51690c984841e124c3c470292021d11ae4c431e7dea6140a25a78ae5311c13d5b002816b3a651817980666a664399d}
\pessHexLine{c9d2788644e605535c93b846efda143a5930335b708d31dcdb0d04cb5117d689a347c3e1a6affd329da2096481020e9763c5d347979894ced2872834f679f5d2cba65291b2fc095b6c518eadbd4e6c73b82dd72b54482693a78fb9e0067b63cc381347325b0a997396c14f5ca47271c08a02d3233e97668372ccc6196a2fef594959e0c990e545866a805a962a410d43642a99352678e6838c69e76920a4b071}
\pessHexLine{2b8d1505daa723d06846b270fee6ecf29044983132cad0de57f7edcf16c30093875850c8bfb67bc19cb2e0c4851928d887275c1b58bdfd3d82f08296eeedf4199ea0927071b666af6961166728a666b6a3aa97a8c515da789194ab37c0e8ff15643b3baa43efdfc20569d039e59cf62f68bdf7e20651519049f21c8434cc397047ac7e7e73071e7c7793e26bcc43cf195eecafdebe8f5e8461b7ebde76bfbc4f}
\pessHexLine{a2d756f66b4f43436f03598a14d32162aac146a551b5dbbd4f3caab5a2e54b3a42908090c08d8a920d6a43f89859176b11b0fae50f585b1ca438a94be747cda648acfeb998a1c20020a9d3ffbcd0b0ff005cf2bd5d06765ca5d95a071b186217e4fa1c1fcda94738f64a7645b0a72ec087dd401f5ed2092770802c6df3fbb567378e8d2556709f7bb13a99615a66983a42cdd727bebae4096752a59f36b91d81}
\pessHexLine{235436ea1483750d87cf3d74c393a73225d4442491d4340c71ce2fe948e86af499f37ec0c4b98e33aaf28d9c403829059c1324e87c5b02333287b0ea6447de94ca279b3c1f2e8b641bb273aa8733083772d60e6b9fb8cea32ab3aa14b5bccff0295464b86b4524308ac7d43d1a457568bc2a6b4cadee9fbfad95a4907aa8a4e950077344be53af20c561cb8cebe7ede1b8e27de022e342794c5594f58cc1bc30}
\pessHexLine{b1f69daa3addb7491d2f6db21770ba7af76b759a5abce1624ae050cc24b3cdb074d64674d045023beb14585f2b836fa69e59081645b6a4d121a6aaa7a65459b46d7bf928a24dca2d5e1a07aecab0cdc8758aeab9859ceb5adb64ab56d3ac052948f5e92666eaa315724695c2b32028149f33e366ae4b8917994b21e1d509f42827c7cb025fc329350e436f7072b67eef9db92c84856dc7e4de89452e4c697502}
\pessHexLine{ab77bf395a8f6825cc1b9ac36104af8ceb64ef5fc3abb1ab54dbd65e7b7187ae4f1131dcae9d625d19d7aa625203beb4a88e08dc5670e445665835f7f30e8473628817529dbb16e7f8abe5d5c76ab7d543d63c6de2d54727182afeed5eb23eb4b54305e40efe7fffa6b57ff3b67f0dc0096cdaa8323152d18a4a8d7244538f3b6d7849b643484d274e9836a30ce3bc502e2c3cee46f6d750499345877117561f}
\pessHexLine{fe246a87c77bab0f7f45d7a5cdd81ce17babf930dedbe46e69237a237f2fee560abe27d61679af21bbd3ad61a467746b446d6172e3c0a508efddb5a399ba82bb8aed37c3ca45bf39d1a586c345929529dd446aa1d5a16b9d68c24d03be4ff633e3db99434118fad9f198d90cb881b1b3313e7628fdd8ded5860aa145b85b3725bbd8b743dedd00ee0e2b0dfe5a59772ccb1435c9f7fda655bb9f3564fcc5da16}
\pessHexLine{a9f5ad99b595becf9b32b6badd64b9b5a582a984de368c4854d5f95c1a6e16b819ff763eeb9c5a4d1eade74185d583d67d61a49a4becb6443734ad98a085615b332c4da96446f4f035b45ed36362e0808a6614d1c3e23cc3ce814376b7433c6a9239606f038df48dec9783dee8079f1c7f0434c3f375b42bac3898dc0e111708296c9d74a93e867683ee4e594c34eb8c2a240164bcf49e138ad2916d15e06fcf}
\pessHexLine{7121b5bb081383a04fb39128f3a8963aa32b9815e791575f0d5c12b7bc886ccb19e56536929351ad984f67edde44df0e02a7369ec450637f46c669ac2e71d63172e1bab7e42994622233526737bf0199e39445d598b591eb347a287b1d9b41b2e6ac49f84d5f56fe7a33726e7a736c8f761f8ed4a6db9de306885a2e57345b9da7728c0ca6c8722a536e96d1f63a0850a4f6efbfbf26ff05504b030414000000}
\pessHexLine{08000000210003eee7b9c5050000950e000023000000416e616c797369732f515241434d506879736963616c526561646261636b2e6c65616ead57cd6edb4610bef329a6399108c3d8eea570a2008e932087fc2896d114095c61498ec48dc95d6ab994e5fe00a95104e9ad2d50f4981edb27e8bd7d133d496796a24c59961d14916199dc9dfff9e6dbb52c4a6d2cec29919f56b28a5e1ceced3fed67f49c88bc}
\pessHexLine{4f5b9527af1219608e89955a79deed5b9fc16186604f3464229f62057a043845730a569408a82c3d7ef5fc006c86d24021aa634c41d7b6ac6d0552590dc24b74516805a35c8c41a81494283082bd3495ec86a4e0d5539dc20ec88aed402ced89acd0d9cdc54904b76e7bac53952241e83f1c0c5623be5fa763b49e2e5141b361b014860279a94dba67a4cd0ab432e91b3d36a28017b550b62ef6f2313c924a5a}
\pessHexLine{dc8b319742f5757eaa742145ded87a2955aa4ff6455962da97536d57560e459c534106284c923d9c6152bb6cfa5417d3c81dcae418a9dcced8b3ba4023938128ca1ccd0156ba3609e93bc37b093d566d6003b7b52f4d524beb29ada880544ff607d5a23715daa12e9dc742cc1e531036464135dff97c8b3f17040e307980a5cde00bde5b4f6f5f5353c518e101aa0aa932da55ed9092f1bc14a9e914444a15fd}
\pessHexLine{56c12ecc7ffced7bf0053d3d6f3cf8f7a5fd12135041408bf7b5cee1dfdfa15d84dd1e4947b21ae802431151b31ec056e079a5915361919bae0d162028b7290e19451d47af9fe12b341ad411f8e525e6c9a507f461b5be20142ab0a64628a36dfadd81de32785f54fb044099b2d332e0b8e253d23527f09ab5878936860a7cc46b89a8a83d259c502160fee1cf389cce3ffc453bcd460c77efdc0333ca3d6f2a}
\pessHexLine{8c74cdf1733014e01359590e3d007fd224112c93981c75c419a2b4fffe2d08fa7e0ff9cd9b26a4e7bb3021ddaa10794efb137adff9dacfa31cd5d86637cde22108bc5c13fc41692b5c1b6ea8f9d9db1bd0bb079748af09a7f3b31f56856f6f6f5d2a76d68899abc4689c8d1363ccf00b03da9fecf628152e0b7be3af33f039ca9bdbeb269eb4d113d78c1626f675ad2c1970ea933595838d2aa671b6ae62843a}
\pessHexLine{6eb5ec79accf4d8ae69a803badab10d38a9ab33e2f117f813f70026c68a5bcab550c2e6914390a3a8eb20ee21d4d3234242d12756dd0a6e8164a5d43335a6b1869e078d4dfd0a82bc2dde0afebe54d1b59e57891d8e5533aea7a4a324c8e97795eecf22189e5aec70645ca11b8950d9d85052880dfa1e96d06b34ec3dbf9bd64b08e1a86e423d5d18f23465783d63a931547498443fc91a3255a21ee71873007}
\pessHexLine{3459ba14c45982386b16ed44dbd1944ea22eaf71703e2a0e285d28b60a4d35327a7b03b3a0e53ecf932ac9eb1481a9c6118ad7926d49268755490c7a55c08e5997a9ad063b235f8d5f013d270820f9a8b83640667cb5a4e5a63398d391ef8f04fd09b7ceb9b956239da7cb106825ade8fe025ae5a74b32464ae063dc329793d277e0dc38745ca4fe3b8ed359c61d22bd7b2e311d5b410572c7401687220e2b99}
\pessHexLine{62f8984e048eb4926a9ce3b0d3d065bd2fad163aa3ecbb73e4858fd9eefcddcfe4802db5216db418030771d4d8e283a86ded4c1b170b8ddba34b0e4c86d1fcddaf8b5b170ddb378c6c82c079f97b5b6deffdf9fb5f4084bc793d0c887b3a40708b3d574676f786f17c77d6e0ba41c02386730704418382ad65f7935c54ee8e47cff1e9b0e9b6e6b1bfca3809fff3b72b2f5dee863819e638b2a4d6946a69a724}
\pessHexLine{46a21b2cf3a243608ff84335ad21f54c4c11325e71e05adc2016ef17ef3d5452ce7d15bf0d90f8b3442cbc3e1fbb0b6d0d17e184ce67c89157988f426e4e48d34917baa8aa0b4285aaec90578f2e405384995800d2e107677411a93e02906d21f4f112971d8754bf05bef56858f0358d60d56cd3dbb056720ac320dc9c58b7099968a2a67f0d0873310c41e1c4adb87aebd1686d94631ade786d94e73ffdd14c}
\pessHexLine{e86e8bb851ad208b79a8c924f814d7a4de3093dde463ca87d432112c93bf361523c799e560c3b60fab785bec2f0047376ceafc6a45596fb5109fba0834257e7b580c2599bc5884280a228265160774d8d0cfff4fdf4395f2efe6ffcdfe03504b0304140000000800000021002396fce18a0600004f10000027000000416e616c797369732f515241434d506879736963616c5265636f76657279426974732e6c}
\pessHexLine{65616eb557dd6a1b4714bedfa7380d145692add872138c1b171439c181247524c78106478c7647da25bb33ab9959cb5629a4a694f4b6507a999b42dbe7e89be8497aceccaeb46b294e21d4c1ceeeccf9f9e6fc7c73364e33a90c74054bae74acdb2ffadddeb393089f0396f4656e784f6ae37977b7bf80873217219888833652b109875cf3104657c0609c2709089672509c855b56cac4c15b6e208b98e6c044}
\pessHexLine{e8d1e23856da6ceb3c08b8d690e68989b3845fc6620241ac823c365b108b20c9435a428d58e17b961b984915ea366cdff5c88fce58c0e1e4d16050c7fc300f27dc7832e302dc86e2195388f315ea77556ca29423b21325278aa5f02267c2e4693799c0e358c48677473c89993891c9959069cc1267eb552c4239ebb12ce3e1497c214d6de5948d12ae61c0990aa247973cc84d2c059cb08c2b27776a83a19db1}
\pessHexLine{e779ca551c0c588a67577dae65ae301e600d775d680a6003bbd573a1f18414814c311ae40f340fc88da7b919cacc7a4cd9e531823023ce8c86cede0efddc10e8f3e0886726827dda5b3f5e4f5e709bde232e34c7c8481bb5533c8ce7857c6c533cb0f1f7051cc0e2a7df1a7070e8017476769a7ecad45bae0686671a44eb5ea35c791587e853b4761b6f3a37a5761b2d5ca3ffad035739eb2e9c837d146bfa45}
\pessHexLine{7595f6ee5b1b05bc804e70b51162104989e528a055f342ef0582a6bf3a1f2d2bea82ae4a4134964a203caa66a978ba7437b42539ccb070d0a36d16acba3a183cc2e80a512468e28cde2e988a2997c311c9e38e1c19160b587cf8eb78eb68f1e16f1272b1b2965d49eac2c429ed3a4476b758eed3b2856d57db1d5c8fd805875e055820b3184b8e10d1ca508ebfc4f036fdb3d65ea3941f54e55de06af2bb1832}
\pessHexLine{bfd7ea359a67addd56afe9ef35cf1a94cab3d2c2cb5a28cab0de708a5e8f6da11c15c93c2e0ae28c0aa2b0d4ad58aa666edd96ab8fd37a6100f04b16988aeca0d52d7d34fd97ad7ea3754a3cb70da751acc1664d236d5d619b25aed1408e2db18d133621420386a487cd3189913e2d3fc128368ea3a810fb78e0c7b84035382dabd09f61d0e169ac4df11e2e77e6f834e0c620f36940b1106b1690a83257ba94}
\pessHexLine{da199d3762c9f859a5a748141dcc0b99a3ba4c4f86d805b383c319ba981e1c4e1b4e610efece01721e7cd5805de8c01eaa2fdebf03ac1b744b1b08b59d70313111c608163fff6a578fda24f1cfeff665b6855a0096ff88600bd66a63a8e30bfe900e7fd40e0801292d7ef9a35205b51e62e170fc59a1b2387c848b3b4bdcd623f6adaf53b7ac119b8ee7dc6e749ab41591d510df975a569e727b00d3079d3728}
\pessHexLine{7460ad2ff349188b18563bfa7f4e8e6d83684607b1f06bb44a6667f4e898c4591140f1c0b3cf212210f6544b4b68c8e5a6ad2d0daf6c16b4ecca0ea35ac73b74e29b7136da4631817924a1cd58962d1d490b012ba3b5bbeebd75cf0517d40c5e1740159f603560630ef9f4fc6b90299f30b4160ba32455183ee3158604ecdf52911522ad1467011c2de4622c930a5de1d2249062a21c3d3cb1d30952e76ac6d9}
\pessHexLine{9e73f4bf1c742c6b48dc56d0d976c3cbfe7609dd63cb1904e82e678ae13445434fc8f1260eb93088bf601a6de81e46e7f8208c2596b26556baae71be17547fd41e3fc0ebe7fc3b42343b071f379715535e5e45b320afac3ab71888dae56034c36cee6351aee8607fd9f46543ac94e9e8cb39a6dafdd9b2f1ebd76dd937b610ded26b56cb6eb54ab3a2400fe17e511265e26f26fba3388a4acc3666ba820c17a9}
\pessHexLine{dca2f34ad2cb3b1ad905549d90965455467c7a5e11a7a9f3c0722ac3bfef2169b530d10c1ec0b44a31f8de79e32725d5aa92851a5e2271a205210db3d7cf1db1b87e77070ebf810dd26bc2e1e2fac7baf0dddd9d8d62d74e4cdd26d60d4365c5680ca4179a510bc6a2b09037fa738d0c8e28e9e2be69e269899ee8a430d1c3b4183460d5a76b2afd8faa28e76c5d0553fbb6d4322bacdfaa10dbf176c09efbf0}
\pessHexLine{a06f98b0e0caf521aff8f4710de053726b77913bca56e5ae40e398e3e28873bc47dfffb941cf9d675daf38a7d35bf9bcbd777dc1a8f0dd3787bb20280c0dd7d2d802eed6fe9c0646742b48853bacfbe4097e433dba4012d3d6658d76e844b5bea75bf9d07da60d70c492ca7dbdb5719216952494d20949fbcf99b157f810a7667b95db157c616138c4612c32d06e37ca7b48a74b75f569f5848fd7b55723f970}
\pessHexLine{cbccb6e82bb118cc8bd1db728bb65535adc17623272a8e7381e9c68a5c0d3ac3e2df7c337e3aaddd08e30b0b952763b74eb65dfefeb3d5f25814834f19bd79afac4eec79783dd1efc73fbbff05504b03041400000008000000210084e03f8cc3070000ed14000027000000416e616c797369732f515241434d506879736963616c5265636f76657279526174652e6c65616e9d58dd6edbc815bee7539c2e5094}
\pessHexLine{432a8ac5d8c5d65d6fe1283f2ed00d52cbf0025dac893139121951437a38b4e3a217bbc6a248ef7ad3cb626f0ab4bdec8bf421fc243d6766489132936c93c0123973e6fcff7ca37c53954ac3b1e4c56d9dd7d3df9f1ecfbf7a9de173c28b85e62b71cab5f0bcc78f7e066799808de075a3440a35df548550bfa82129e9490b502229af85ba7d54d3395c6fa416aa9e402e93a24973b9f234b2d03725e83c590b}
\pessHexLine{0d05bf4502e03205daa9334eac2b271e365cad8542beabbc264e5378f4d8937c23ea8a27025e3f5f2c860a3f6dd295d05e590909764389caf07c91cb5c8be34b51e45cbe2e8b5b596e7214f1752ed3f266ceab4aa4aff3eb520f56cef865216acbafbf3e273bc9c685e02ac99ebf1549a3f352c2ab6623549e2cac734e455d362a11353c13b216c7c5aa54b9ce3667bc129e2c2579aed124036a911003af163a}
\pessHexLine{2e2bc36bc3df9e207b7d29b8ae213ad8a37f3b04a72279262a9dc12f69cf4bc512dd5ee528d1977008f73ffc8dc1e111447b812fc327cc10ac30a04fcbf47648b28f0c02df7a7ca14555830c0f58bbf2759ea21019ced845b44b35b36cd37cb96c6ab123387091966174101911dd02f10a0facce5959ee1e9da120df1923c3f6810578b07b0bfc2781642c8c0269f858c59ee67ad77e327f86d6449f6e6478b0}
\pessHexLine{6f0d6dd3fc054f74a906823c00bf93d5f9193dffab272c6c1d241984f090c69c8b186d3a7748089121b2fcdcb11ca88474fb63ebc4a0f5b14705572ab1e9948eab2ef76bd4fb29d6688ae5b163d3fdbb7f765b3d9fa2272f6f5125ac7638a7b76bae724adff8928871a7bcd43c9770ffe3bf4e26cfee7ffc371159067dc18ec519ed5a55cd2e2e67fc5ac0bca7988b3449a695b85cfedc64f33965b3a37fd9a3}
\pessHexLine{ef1c3a386193fbc4c4fa998bef0925aee3f0a2c7a10dd3506470d625f0599bb9eef0a2afae8ddce0ac49e4793867c139a6ee9c72f6dce4ec3972106fd1e3e4af2d3d65d0b9c98e9736715eb0b05b307b9825e122a4b430cb27e17efbc4c2b389c999beeaee7034ee03ca6b8c94e7552abf46ef419b32d89d2e738955b98206a87d4202eb6d4fe6380344816d0bfb35479b8bb25c37958be7bcacb52b0b9bc2c9}
\pessHexLine{1a5ff7e00b4818f8ebf665ed76b3152eace0fe2fff802458bb7ca642088c9cd0496aa91ba46e1cb5bf0e8cfcd0cac7faf1b31cf78dc244b255082bd43058854d98041d014974d51e92b8d00a0bfd01df70c0c7158289ff3257c6d8a4e546dbafb89e625d6c9a028380d95dc72a5f651a6258afdb833800305560b67b8e0ee109409f6d895fb6bb3c4d63e48c5fe00fdff16ba9ed22b170e2ad5ce347a3293a68}
\pessHexLine{eb63e65cfa505dc3cb05981425429cb089a18fc742b56e83458fee64d88fd03a70be7434fd5439327ce1231652a64cb5e2b28697cc9d3009e116776d3746c41ff0d388cd1421063163ac2761c8d7853ccb99f3c611fe999c004528c76bfb22f805280cf1ef10bfd819e15fb5d3e29b57e20f429570f5ed96bc5df30bd44cae74162af7c07a543e011ae4f2ee3be0f8f90e8a3054137cfe02ae5042bde14581fb}
\pessHexLine{57f81e5d8cb0625e5112bc92a5e606487c26efefbefb0c8ebe1c13fc8038bdbffb7e48fc78b6374a7667c9d487c88ed35419320245f4226a8ce3d5e1119a42ce2369f471872313b5a4a6bd7504951d9d037f21445a9b0303ad86c2d9887dc8907983b9fefc5a4833ecdc984a6c8276fb061553d67e444fe8d00bbe33f3099aaa088f4e09c3e057840dbd471548f4cab53843fb8adf627f72aa905b3ccfa26882}
\pessHexLine{d9d87929c623d3ddb47dd7e676ec2125afc0b6bca1d0da805844b64650b083058cde08086ca3d0e8edf48417cbaf4ce1ff143768368da69191dbc31286eda08fd61b7a37b07d2148b445f35304fbb267744b5d10b529cc3affa3a0caa4efaeaca9ce6deb9b4e1973fda1de74c7d5c78f9b76307a3a2bc0cfcd18c07b49e5bc5e58e38d61a35a90cebe6b8c1a72369d75fcd4083f65fdf8805fab16d9306017b5}
\pessHexLine{ec6e3af56e08d27eba7e962ecdaf8d7f44b1c43e17334ca341286ed498b8ff5ffd8f4adba2cb6c35c91a872f1fd6a5d3e093aa13737c00a7cdeef08260963005306ae8e91bd545d124f05885fc24853e5dfad62f97585a137d332170e3dce300b6d1a0ed02fd6a526249280f0fff269e641baa5582830078d32d6e3b14189bfffea073d0b019f40e66af3fd6a0feed86568697203a6e0d7e1f7dcb09d12e45cb}
\pessHexLine{dd89acd8cfb7521ef8cb72ddff0005749750fb8673bb91cbb268af1bbf0644033976e25cdf629eb6261a50164366d170e7a11692746940c3390a5e99566e7f203815cbc25ef0a71421e32b0441ed8dc2757da3938d3211b86b86699c7db7755d135aadddae05b7492957aabb59ec201f5bebfefb571f80a72d3edc05506827a224aad0786412699cf0d44eb2526961f07174614789993f045432aa81436847b2}
\pessHexLine{d9e96087d9bec36dd5df2eb653db2af6a685537e468f6f10f354ee371f4a4a3fbad8c21e37177ddffe2a33c7fcaff144f0be49d95eebf1ebef8cc43b3c880ca8d5f4e763006353d33238a4e301d63e7d5ff8fe6c669e1eefefed5c244ecd48da99e53b054bd374d6bb79d2c4405d1e1436748e375e36be7c03d99b2e6b4d48135eeb9880d47fff7378444ab1e9a652e39930f41a8353067ffab2cb7c7503dfdc}
\pessHexLine{fff9afddfd85d775994c3a19b8f4ed56748f35226f594a29562e09173dc5ec06259915138b2b276997af45dd42a6f4f7fedf05ff07504b0304140000000800000021008fda27a31f0700007511000024000000416e616c797369732f515241434d506879736963616c5265676973746572732e6c65616e85585f6fdb36107fd7a7e00a0c902cd7addd162d8a65839366e886b64b9bc0055a340223d136378994}
\pessHexLine{49ca8ef7d47543d1bd0d03863df665c0b6cfb16f924fb23b92fa633b4dd254a278c7e3ddf1777f185e9452193216345f6bae07cf5f8c0f9e1ecd619cd2fc054be592a9f50b6a58c0afe23ce1e90fcce820b875f333b2cf05556ba2d88c6bc3144965258c2653a98899335232a591200cf95e72786a03f2fba4e0e72cbba968c6cf039a658a694d32d02003115464848b8c950c1ec2e46b5230aa2bc532222bdc}
\pessHexLine{431b59965ccc88b19a0cc8cd5b81a005d3254d19393a3c3ede5478bfca66cc041204124750aca428ef6b2eb861e33396732a8e64be16b2e034272f617fb93aa065c9b223be946663e6849ee54c3b79c78caa747e78ced2ca7029c8b3aa608aa7c7b42873a65e302d2b95324d9e575498aa38b69f075ca51537f5e4117880658d0c27f88882efdcaedee135fb58cc727628c059e0834048181565655029a2596a}
\pessHexLine{45686612595a8d0a7afe189434678c828ce1fddbf8b3c50087ff8895664e901a04a5e24b3826924bf01e9c051c9a00cf4e1538799f9b094b4928c84372f1cb1f11bcc08b665d32127a9a80c9bd80d4f303393d5c547c49429820e1e8544411b9f8f88fe3062a4cf7fd8791f831ad0449c8de97444df38d8f8b8fff0641c6a64e95ae12b85f180ee33014712ae74c01724eb8555713d8f54e0f08a3288a62780f}
\pessHexLine{ed7bc533b018a7ef453815830814e2504544dc8e60612f9525878314b188ac0a168b567c570da0dfb764aa8ac325135b64d82207892be4f4b8771a026138ea85ab7818dfbd7fc70ea2d351143fe8ad820022492a5634519694005510ba0fc106c8f1deb8f8f07733d32ad79dedeeb831dfe80a6a9dadbd9213fc5a52c51159c919f27aca09529c73ac2a7efa314ecf19cdbc86303da74b460e3aaa7a2fe23e38}
\pessHexLine{93c8e9e76474bb174ee23b51cd3feef07755de58f4389ec4c37ac5d3ce8a100123103057e26053daddde2406f7df4145806a25b3739a1a046acbe61036899f027c261e46b0e05e7ccf02280c4f62f845b41cc493a8df2e9cc4f7fbe3be05583b89073eae0f7cdc1cf8d8a2bc763c0973a2c0bc2770f20e45e1a2c6d3eb67ec1553922cde74d831af01fdc35b42e1f981e471acfa30fe822c60ad2e689e037d01}
\pessHexLine{dfa3d3301fe44ccccc3c567e1045818b7a212153637ab8212edebdbd81febc847b8739bb78f7d326f3ade1ed4bd9de39367515db184edfb29d40361cfb3a112e1eee8129e816dc0d1fef20c8404b70e18e88a2d67e170d407180c0a5a34b2cff164b965d6c4775d97842d7105f57eb41c23a5fc077e4f64255fcae6ecb7b511bdb36625d94c1f160fd3b77c9c512a0f0100559f3d7bf3aa16d45d5110b950972}
\pessHexLine{42b32e012824f02f74101994529304234cadc8eb5a64c200393e84e62829f425e6f01c6a966e2ad2405053299a7f03cbac6b70ad4255b10a87777ba3d3163f83262af502653ea366a017ca80468966f9748bbf66a660753b6d2d854ae12d4419a55ca1087c293e9b83ffcfd6d833f08c81b79103a8902e80696ac860d0483e03c9b72ddc5b8711f007377cc90dfaae125399779366e94f1aecf42ec36d413878}
\pessHexLine{1485a0d7d23915337472ab6a6f387a001459b0190d022ed2bcca18c180b461d79cb54f6ac9d466359b15ea5a9952951144ba5578a344a0f290b52dfb9ce6531f0f07d871010a2d061724dea52907cdc5e5226b00b528b027c67f64e0c9415192b056d7ea86705fb4365948b129170c33e5bc9f435b31c573c2a7215f25648ee9cc8bf7dd61b8d29b192ddb69269c23c23ae6614186f96b6fd73a4772b595d81e}
\pessHexLine{a3599fa452cc14093b6bbe53d8627a71d1c0282af4d62230a60d950d4aa964d6dfe6dd9cd055d17756fad79ba692788816558ece01003aa4260ebcba4ad3c4476903145bd89ddfb73c631392879e2bffbb87697cdfd8166b9b5ef4f61936a70349e621b490d8d162c2b130745bd49d90dbc3791a92025f32d79cbec45e2ac920b50a0df941dbb5d160543bf8da00f6bac28a6113b820aed1e7512dfad35a39cb}
\pessHexLine{9b68de5a674978a217ef7f6bb364a3f11b4b7749f43a652dab3bd36ede717c0919d5b0aa6d6a12e27334c7de005a73165ba9ce1b719da62da4aece8b1b0561b1551020a02c00c082c6e97891da09c3bab1b7b56cafd5f6d321a7e772453acbc0ca9f49ddff5b3153250bbb9e742e03aeffdfb8195c7519b82e827d8ede34260cf7a5ccc97f7fc2b0ab214cbc7a2a33d4102b35b488c86275de39344b43319165}
\pessHexLine{f376d4179cfa66e18b7c87d9ed6ad936fa838bf7bf3bef6c465f47762dfdb270b062917a376a86b59f23d735242046c3b59e480108bf36ad55e29a3c7706e6f4d15df6b38fa879d356529b916a44b1f312aff4700d2ae0e25391b449f6de34e843ebab5bd1bd9ff99eba8ae1d7dec062bc39eeb50e81fe19cd8476a2887a6e14d9c1ca0d6054f5ec031c739af6f0ead989b18e3f7c79efe31b12b47d4bc15cac}
\pessHexLine{01d67c3570a6e0eccce23c08185c8ae0ffa7ffeaf03f504b03041400000008000000210063a4f93429050000410b000020000000416e616c797369732f515241434d506879736963616c52657365742e6c65616e9d565b8bdc36147ef7af38cd43b0bb1327d94229d34ecaded22924cb6627b090251964f978acae2c7964792e944228a534af853ea70f85b67f6b7e498f647bc6b39b5ee8320bd2d1b97cface}
\pessHexLine{451645a98d8523c5e4ba1255fce2f2e8e4f9454e6bcee4893618040f1f7c042f7304a116682a840a2572ab0d18942c4129d40cb4024b2a5c225390199cd7a8f81ab89675a1405401838af424a968658d961253c8a4282141bb44543baf5c17656d9915e493a9146ad593c48143326316a1606b60696ab0aa486f4df10d22a4a2b242710b4b4127a0338feb1b2d9425bc333a4513c383878162055625e3081767}
\pessHexLine{93c9febd8feb748636d025e16a0e0c96cc10e42b6dd223236c5ea015fcc2e8996105bca899b275712467f0542861f1c8d1c2d485966ba50bc164e3eb4aa8542f4f5859627a2116daee495eb24412e40932c3f3b315f2da7370c14a348dde4bc16fd0568db3f3ba4023f88415a544738995ae0d277beff88873c74b0b6ce28f4e84e1b5b081d21da3148f78e72e4c50a19dead2472cd86a4c206c82cc5670f8c9}
\pessHexLine{23f7774be112f929963687cfdc5983e8586b97ff13722e08521ff998c9055641b06046f8b0df2e61089b1f7ef90e42060958da1175b08c20cc59423bb679f76be277b6dd59b74bdc2ef1bb204831f345e4b242e267945d08bf72c5417e86a300e03ab63acbb41410ba820016b58ba45bd87631550814796fb77796d8e8751050355153143eec1417a888a121848aaa73815d3d845b50cddddc8ddc3d9c8f28f6}
\pessHexLine{5627bab23167a43282c70dd63d1f9def698fb370de7016c1f539be42a361fe9a4243d9894309a6e3c10902a9a99a41e9b69dee2d36dfbfbd07a327b0247093b6e3ae444a790ce7c3d13c02e78dbcdcb1a4f6ec6c7b6975a9a6be8879ae354d86d0b93d153341c05b7fe42dda939760dacc351d4f4d15de10e857cf750a6430f465d4301286dd54e8987517700c12b6edd9d78a6ad99fdc0a24e1e64e6c27ba89}
\pessHexLine{c93e82c79f4631b5f9b32a398547bbcc76b0a638a71805930406e6b079f71b1cbe51d12db4841276379977fcc10de5b5e18c96c311246bd2ccd90261ecb67dfebb8c736d0c09bc8b26ae77447669258a9266aca48967614c925a5151a7dbc024314bb81ebfee82e409848b964bc7699834bde98bd253b5e85d9eb02eb6200138ab688e2ce08bcf9f808f7cddb31e34a51797baf28e5c485c31eeaadb556b4723}
\pessHexLine{4d5f1a187e52ff2b8be1aa85da9b1ef1c4368dec2185b95331c8526aa855c3ed1dcabb7448b4b076f7a1615f3643e11f1a12564d84d07b27cbc14d34f06b06eb884285fe2a6d36a3b85a17c54e7bd5d35e45b0f9e977ef0d68f516c400841b55b0f9f1e706bc2060a36eb9da722edc9b08bd1209c56e200efba6220331b2ee51533b376fde40d86180fbf7b73c458092dab217ce8373fb6937171b428467c160}
\pessHexLine{2668d46ddefff1e57490d5f47043ee3a3e1c8388626b98a2bea6e78d5a636ac42c2702a3cdfb3fbbea033b18031bec2b30db092466f406677290af06fd26db65d0d7892b289e3335a3c209a78369443fcf1925e198d1374ad757d35d1fec0e83ae7cbbfcf82aee89d89e68dba24e44d89ac9e4dd9db5c3dd71e62a4a662e5d616ffa3d65ae7dab733fb763de3caf7495d051376d132863896a663d8f87912f26}
\pessHexLine{91d678858e9eed989477de8536aaf97f51cd7f8a6a3e14f5f0e3506607263bd80ed8f6c3613b7cfb06d1c1e3db3ddfbe5c1fec7ac63954700c254dbaeed51ab645b9e37c5711ceb22a0985619206c20c5b0d77469f87e4addcf96b025a53231cf847b569ae7e8db4e61f70b9376669a30b9cb1204095baffbfff48fc0b504b0304140000000800000021003c3630e782060000c910000024000000416e616c79}
\pessHexLine{7369732f515241434d506879736963616c526f757465436f73742e6c65616ea557516fdb460c7ef7afe0060c932ccf4dbc60d88a75839ba46981a6cb9234013664c6593adb42a43be7748a9bb7add843f7b8873df765c0b6bf955fb28f77922dc54ebba1452a4b47f2238fe491bc349f6b6369a8447653a445fffbe3e1eee1d10cefb1c80e4571d9e93cf8ec233ad6a59509e5c25c4a43422564a448c622be24}
\pessHexLine{7d2dcd0c1f7ddad5a5b234d67646496a646c53ad0ad213b233d94964ac934a765a0a93f47899269998bab51cba7aee2dd6f39b544d498a7846a99a9716caa66961a5e977f6795198fcd382ec42835759a3b34c9a8262a1a89809231d7021723c62232c0b4c204ca58a750e38c186f5e9b3071d05a6622e624947fb2727edcd3f2e93a9b41d3d978a3cc1c839d0133ad726199ad4ce7269d3f8c8e8a911397d5f}
\pessHexLine{0a65cb7c984de949aa522b876399a5421de9ec46e93c1599c73a4f55a217bb623e97c9517aad6d6be5548c3359d08914269eedbf9271c9c6d291984be3f94ed3f852dac283bd287369d2f844e473f8e05816ba3431e41df030c66b511b76e248bba989cbd47694ae9d017d54f860750a69477aee34e6e2d5531861c752d882069f6ff1bf3b0cc732de937384fb4ba621c41317bc5d5d580a143da4db5fff08e9}
\pessHexLine{e1231a74839dae7586938a44921818f63805b08a76ba3eabced304482afabcabc268c78119cebaa1c9d7c09000fbd7523979974c4e25e4388b1e230d131096a6a82518a7550b2b50d176d80d06dda52a15353f427c4d0ca7120ced749058dac8dc1b369a23b2c072fa9016b582db377fb5d61c12748d6f3a44193c70c65fd7c2a4ecfbd1985941d1632b5245b76fff7ed21bf586bdfddbb7ff30639dfb4e5d85}
\pessHexLine{70ca04efcfe6f2392f7b6fba659f76457f00fa4c5c4bda6d98bb740f9bc66b233df9c447ea341a222ce708c51987a2123e6808af9cde92deaec4b7a32fb6f08a97f0a7017c58431c362056a15a83805e406c0fbeea0667354437d88ecec21a68ef8edf973e6e6e643f3a08a3c3681742f295882dfb76c5e0a039f47b00df630d4fa29dde1ebcdee9d4c16924cb8f2fe40fd26852179d556e56491814d6a48944}
\pessHexLine{a99be080a06629549b58cc29d3344ba9b0622a6b9c00856a26513779033ae32c847db03650a84bd7f21427dda57ceb9484748f8ab02fd9060e453f464c28021af9f8d4d6d5072f6cd953d911561201c7e3405864fa3a2635ced26af7ceb40fdf3b67ee8283d7da31080bd459afc37aa7d4a57671af3708e9b7a8b7b49247bd38608fbcd717db6ba2ec965a2fa4908578b61dd2ae0a599a7fb85f9c11cd1453f4}
\pessHexLine{5ff06a9cdbdffe5c1d0bc5156905e8ddfb2170752d5b552cfcedf70e70747a787bd93bc35b55bdaab65f7be57fe96da938ec9d57901c91251e788c9ca44a32cf0b61fb48a211aa2aff98743a43236aaffaefbcccf8dbff4c2c0dd6d8f6e9200ce930a451efdb111785aaf29cb00977785fd2d9b2c6fc371b4efad6080c478e5019a22728da85b76744c1f8869dc7be7a485b5f0f4258730e6b9ac5292303e273}
\pessHexLine{b4872a8faeee56abab8b063bcf2ea0bff999049e6f288b2283918bbea62bcec15c6419e857f81efc1464304b4ded2c32d54b1876328db98894f613147dac6e5ffffc313dfa863670af3127b7af7f69333fd8dedac8f6dab39977b10d512b1c9bab97be7060ff0f1f612bec16d6c68fd728e1b012a57e0de2796dfd4c64930ac28fb09917bf5a1339be57c47865eb2208f3652d6557b67e6778187eb7c16b58cf}
\pessHexLine{1c0aa6cb15cf32ba75c43784a2ea583ce8d72d2145a09f6d283cc1e56a38aa4b73c1199f4e702a51e8144c95592129abc8499bea76e0187843150f9f6f70c5da54b702ccba10dcc239e0a43b810d4999c9fe829525dce45ba50f5ba580a315b1ff61e44a1daf7a755b580f763087763762765d77c0c3373b3484e77ae1c51994d2fe355c5d848ef414877613ed7259999c43a1e6a8e1d3b6eb82db37bf937373}
\pessHexLine{0f86357ccfc1be026522d86c6b4a09dc883670389a675876e97b81fcf35d48150717928896632dbb15932d2645dba81a28cccbb6866d8e18b3f0a36a73a3775ce0d5adfa054fc32e7a75c77015f4692bfd563d6f93e1cc70b7ff7840ef8e56cbedf7c3fe36d64b35d15972c7b6ca1e9071cfc2dcbea94ebf8fe8cce77a5c1fbff6cd81d7ee7c87f4883811467526bc97bf7615cec0827ec459479bec17653ec2}
\pessHexLine{55b7b0230c89144c4a850e31e262602659d8abb878561b952abde6057b33977e05ddf1a2e3e1e4c5728b0d64ec123fa0a47c9986d747153b6ed8dc992eee696eeb6ded692baf43bfb04ce330f441bb5fca3d9b627e01a550e28e84fff7dfd3ff05504b0304140000000800000021006777666558060000970f000022000000416e616c797369732f515241434d506879736963616c526f7574696e672e6c6561}
\pessHexLine{6ead574d6fdb3618beeb57bceb496a5235490bac48eb024edaad03b22c8d8b1558901ab4445b4c24d22625c72976e8b2a1e86e43b19d7b19b0ed6ff997ec2129f923b1d31d162332c5f7fbfbb528864a97d4962cbf34c2c42f8fdbfbdf1e6538272cff46965c8f596e02b1124df321d33c6debe2b5d26910dcbff705b5d354736348abaa1472404a529971ea57794e4396a63ca55224e7bc24cd07c240404c7b}
\pessHexLine{aacc1cd6306386074ca6ee4d7396f658720eba32335419eeae0d2b38a53c5129d79b7421409b8a7e9f6b2e4b1a544ca726a67bf703093c336409a7a3e79dceb2657b553ae065a0865cd2922d642d696b302d38f43cd26aa059412f2b26cbaa68e703fa4a4851f2768fe782c923955f4a5508967b5eaf854cd5c53e1b0e797a24c6aa5cba79c57a3937d4e14c27d9f3094fe022f8e7880db9f678af9c6b8c6776}
\pessHexLine{58155c8ba4c38a61cef53137aad209e81de376925837d78a751c685fe8a4126520954c5431ac4a2b8f0c4fac98c0f0b2ab864e62c1262fa044d9e3ac34b4f360cbfe5d4338e6c9333e84731f595820a4299984337df40e3985927669facb1f11be0ef90f5c2b0aebd04adcb568fae9efde2555b2aff226e88f49157cc0a69ffe9933643e63d670aca17b028aae60bb005ee01d8c9916cef830270d6e07c834cf}
\pessHexLine{391c35324e6a11a3d305749b02807f78470ccf0f946f6c20c9183da111684dc190c6bb34c2fbce9b308f732e0765b6a1eb431405b9427a915425738ebc23a757efee50eb29adc0be819c4eaf7e5a46bebfbdb512edcaa3e9dbd06c293ab45748b0a62ec3d16e0ba658b75869f67105c743cb8ded9b2c0e1aed3396f76b16fbaa42a1e59e7c7483e4782d89f6c26e926826cf1baa72aeeb771a15fe1985174227}
\pessHexLine{101814e70a4703d1068f928ca39bd87a503629f694caa30506670d03e30a14354be11ad72dc567390c6be4478b922690e44bbde31ad4ff28260852de272eada0b43612551310e528cc0b5b404d91c285f575555bfe90a6ef3f128ae97b9e78dc2f4efc5bacfa87ccd24fe29d783bc650d8bc01f0d76049b48268c7417b50873369bb2cee7d284e4112864c175fdbe68d6b7b3e501764b38f6c3e91b0c4642207}
\pessHexLine{7a2106d92ad8993ff8304731b76f156d7f19c5e8f507a6f78c5c1f4bf22ab5c3252557ce01668ad2bc687cd6c52ca15d6745e3451b8a1109ba96416734217853571c6efbdd51c090e9879fd12f76dd20dc44cc7c6e138b9c76adb903d15ffe22d162f1b63b99560fb849462cde89ec4dcd90bcf75a5b1ecb896e19f7123a755ab5061fbd039ed48170bdb277092eaa573204177d33579b994083b420510ff7ae}
\pessHexLine{116ff962d2c14e10656c8ca92d4a8b9a89b8846ea69b97b386dceddb8eec3d33f365146f37a4990d126881d610430ad2211eaa0b9cbbf64b03092ce56e0b2687e8ea18eb22e591333d34197260a9ff5b474e7ffd73318369cd8889a246137f6de699dfeda11da537946ff013d4fd2ecd7b800da493baf36651aeab296829d1c4c6dc57f36b91965937150597069dcd38da08e1731e5867fedcee46579b2233fd}
\pessHexLine{c16ea6cfb386f57aad7ccca971ca353a07d21774327dff1b360e3eb18e9d6b7ceaf37ec292923eab6ce8ec011831aac15dda896a631b53e686946c00431eaef7e5add921ae27893baf0c7db060629de4cea4d3469381f5935b15bb89d21a3505cd173fd72a3dccd5bc026c66473ebfc3b3589883850447eed4c9ebcb7c190a374716b2bd82ca53ec5c83c065969fc1fecdb04ae797745237a54d6cc95d668c4a}
\pessHexLine{36d1b9633e296de372676bef5b6c36a75899ed0a3e08663dceafcd5d345114328221fa30154039dfdbeb214d3cc7bedddc36d33eaa3ba39b25aea4e61cb427c96708e932dcf1752896d70ccb955b8bea3820076dcda5b44561c75665078148ab9cc71756601acde86c63a8dbacd5d002a1b5e5c48ccf531cb02d1b7af2f829e93e1a229b11f3a237a7e5e6da7631aa15cf6cdd79e56321910633d6362074929d}
\pessHexLine{826754f7696719d0f2dbd0ac6c31b1ec678321149bd02672e361863376286e17d245f32324bcde0b9134760c6e1cfbf3dcd56e383a85b61af5c2f021f6f8bb2b7d7ad725a07df8a119f62b8922c036b634c757c817933addc7f40085af2c5aab9ec86e428de9d1fcded2cf675fa3d898b0ce2ce32c4e480bdfbe0177dbc48a09976d9ed7f3edb6390512fc2043352d7bb8dbd7aaf80f5b27dcbcca172ebf7cef}
\pessHexLine{8426b6126d31c3913f3ead7ba2d72e08b84cedfffa1fa6ff02504b030414000000080000002100672c7f9cf2020000240600001e000000416e616c797369732f515241434d506879736963616c52756e2e6c65616e7d54cd6adb4010beeb29a637091ca7c712c821711d7248c169e290108c5849237b1d695759ad6c8b1028b484f4560a85de726d5fcb4fd2d95dc996a189b1e4d9d96ffebe9931cf0ba9341c}
\pessHexLine{0996d5252ffbe79f8f069f46339263968d949c2a967bfc2dd0515e643c254973293c6f7fef1d0c241994dc28405519422a15e00ae34ab3888eac6b02f4d54b0919ab65a54b90a9a7670825cb11144e79a951f5e192548a893ba804d74cd5c04b121329c85b4a08c0051aada09f12fbb0b7ef09f250162c46180d2f2e76933eae92296a4f1628c05d282c98c204ce2b267495ef54d52a1d684735c89089015771}
\pessHexLine{c575ab3b6509cb994a3c21454c54345597185b8a4ad4a12cac939cad4e91291d21a3ca3fbc371fcf5b30c5adc5c335dcc0015cd6053ec2ed09179a24b89e6ce59b89e7c99c427734448261502acc01f3089310ef2bbe001fc9d735acbf7f859b00fc059d2e34d3e43020d122dd19610187f4ac9f7f03f6cb3acfe1e010a2da03482b812b0d469491665cc0fae5cfaaa7d26cfdf2d7a0085fa9b9a9748116a696}
\pessHexLine{70bbf51db2a2c86a0809c74503ebc149252c357dc39683f4606892b6d19dc6bd271d7a6e3f62cc13230eef0d2b0f4baa63fdedd7a3b7a95f552294229c4b6207fc82ee9b993eb3d346742c835d622865007f449a713369448f3fee9c0d79a5ac548c1b065bb334635352dec0fae9271c4b9911944d151ae4faf90bac7a602114711510c745bfe45341b233e714c1a408fe1d6aba4cb92a75d0edc321b8c86d3c}
\pessHexLine{88b65db441db8ebafb59da045e5060dbd5b1a9addbdac67d6b106d0d226b30ea373b45246cc5ff79685ccc5d1368a6ecb9e8530fce688bc124ebefacfe402608f3e0ad72c9d8b0df54edd89b6fc63123bb2b731ad9d1015f211709ae5afb71d04ce0260bda059bc8151037b3a8b77efad1d911737419d6a155d32e742695e6367429d8a6f63a96130a3463041952f9576f55d416b3296267ab00e2191353748d}
\pessHexLine{7acd8d9d59bf71590741d7adf3628a36e3d4736be43668bb4c93869721ed138ac43cafff4bfe03504b03041400000008000000210090eedcf597040000ee0a000022000000416e616c797369732f515241434d506879736963616c52756e436f73742e6c65616e85565d6e1b37107edf534cf3b4921c395150a010ea0292e222059254910c0468d01a14772451e6922b922bdb794a8d3eb807e80d0af45e3e49}
\pessHexLine{87e4aea5b564db800572f9cdcc37df0c7f445e68e360a098bcb6c2763f4d06a30fe3258d3993ef8475da5c27e229d0d8e8856179921cbffc0e46ba540edc1281e58514730238a11508659d29b91f5b9a8036199a2e0cb55b42260cc69544a88dbec060efd84c2258c7167804b3323815066c4158c32430958161ea02b8b6ce9293f9dc7b7c799c2896a32d1847189f4ea74db2c3325ba04b74810ae282c18219}
\pessHexLine{cce033511a18e196393ac1aba4e053c9942bf3815cc0cf42098783194ac1d458cb6ba573c164f4f559a84c5f8e58516036161bed1a5fce7c2e16a6c80c5f9e5e212f83286356a089b833c12fd0d9e8ec6399a3117cea25443341ab4bc3c93e381e701ada9ad8342c8d84e1a57089d28aebbc282beda2aa894577ae8b10316757ef88849b2123cd7a6f5ef9bf078009f2b758505d7ef06b91d15b541649041d04}
\pessHexLine{3a23ded5424523aa184a9d6c9811217e2ac1401fde5313c1dd5fffb4205dd3348cbe7cc4dfd06858ffbe03f755a0f5db6fc0e8f71664a7638e68fc23acc9d6e64c4a5a5fd3bcf7472abb12d5c22d3ba61ab45a89d4546150dac59e7ba1ee6ebebd80939fe0007a0f9cddddfcd9041fbf7e7510761361e629d820cb4c8079adfcc4d72c5df74f28152f8b8fe67f6e20f52c3baff75dbcafd92f999c572ee2f692}
\pessHexLine{d17cbd673279d4c4c460fb267e0bd5566ecbf557bf3f9f21bc2d5d5dce033aef16d851f9264427c36c8a98d9e0b8217753559a0eeb8e495734a22d08a92e1d1ada57600e94dc167532f54131f527c8e906958bf13c7b48dfb4631a3d1f64ce381d73d4c35c58efc5aff88e23d7422daae9b04abcf77d0b422f12d124d9d793d704c89ddea0b90e0446e1907a524f48b92e046df3182ff0744992e17c7b427a37}
\pessHexLine{90d22949620cb5962de89f241076ba363b49aec1633a10e488638201a469e0d7eabeeef4da3be1da8ae86ff08c2a257fa163ae72e59ba1456e8cd73c0b8954fe23af229e92153a527174bc3498c4c8183fa573c263ad7033af088ffbdc91de73262db682353c87a5cb05c961e3d219e90c61d5dd30922992a0cec69adcbaea84c3c527ff8d1427c8329f21b9f0835ac6dee32193a43062c35cb8cdb4c19c4c17}
\pessHexLine{246441263087199490c157b8841c567593f7034b468aa7e98a5aa29dce3b6527f32558b5d3d9cef86be7b2e587399cdcdbc46b6244925882945b2ff3ceaa3deb54569dbcb587cd7c66b36bf2642ee1cbceda39d2094d5f691b24499d4725c97955d2fe833678589a159cc0323e241e45ec866f783b8a418e6c999ff325330bf47cf08a8a76af67b74b97512edccead422dbf473756aedfac68a4e202494ef087}
\pessHexLine{5feb8a9310218e505c965463baab0e04a82fea74c62453f400e9437dbac1dddfffc2fda958555aa2a336a018a5a5ad15b6993f702ca7ab942f1b3a0d3d9d60f49cda3e50d98d1bba02ddddfeb76bba9f7ad90d4f86b84068a2b0c4ac94980d85db42879573529f9c87a5da3547df4a1ee82a9041c784c28cde13f4b4b2876a5cb5d051a344db02575db3236c24e21f0abb19576a2709aaccff3ffeeefb1f504b}
\pessHexLine{030414000000080000002100594e2db6ba060000ae11000022000000416e616c797369732f515241434d506879736963616c53616d706c65722e6c65616eb558cf6fdc4414befbaf7870b2e9764b5321a14291b2a151910a84266d25aab29ad8b3bb13ec19ef78bc9b0d2021c4a11c39207141bd70807f2b7f09df9bb1bdde38a90a128ddaeece7bf3e67bbfbe79135594c63adad722df54aa1a7ff564ffe0f3}
\pessHexLine{a3053ea722df2fca5ccdf0c929a323759dea8971d0734e16a58ba23bb7dfa1938524792e52478514556d6546b95893999183440493583c334a3baa78415a128ee44ada0d2d6b69595ce17c39a6db77222d0a5995229574f4f0f8b841686529603a32a5d4f4552db4ab8b1db8ed62d0dc593ac8a5d007caa6b572c1c0e726ab73612756e874f118683f95ba9213a5c387fd7c6eac728ba213752b27a294f45ce9}
\pessHexLine{ccac0f4459caec48ad8cdb593911a7b9ac76961e897c25ab70f6112cd8203c96c2a68b06595f70a2d26fa5abfa4b4f646a7cc07a6b0fad0f787fe999c855265c1ba99e24606863f24864a210368bb4d1a929cada316aaa64ea735f493735a50f6221ce1f01a73b950288eebdefff5c5100b84f65e916f421cba2d2aa1530506e905452ba7288b3a4b229b3e3500313e59ec994624df7e9f2e7df12fc778812d9}
\pessHexLine{20c07123d3587c1051bb3e36b387cb5aad28c602c57bdfe824a1cbd77f056d48b13c6abe38c35f66b5a6293df884ec2cdff972f9faef285a09abbcdbdf2d03861fe8c517f26b690d2d5f6ea5712e678eac9a2f1cd41eabca05bc719653661bf43df5458e35c82e7ff99378eb38977aee16d8b0606d6c6189b7d78ab6bb5b00716fe7ad1ddd3eb205035f7a7b7bdfdcbc054733f427a6d699cc8ea5cc2aea39e5}
\pessHexLine{fd80cea4f5250a99d368769fe277f5e54f3fbecba1bbf98cc11e99e7dd2ede7f6b6fa8f36da771efbda03fd4b157ac7c3054293b951988c8589040aa2a16e96b4d16ad7e6a16d24aed4e5481f6477db33e31aac19ed4944a56dd417befbf1707c4b7ee26c31352d1612a1bee0215f8c2f5959ca2f7287e6ef0af8f224c804d6f7b3645bba0796065bd50e9c2d3a886d995a453a50528c04a9199da117cadc67e}
\pessHexLine{4b2e365888d0ec33638bcaefa9642e39185047b7929839f02e0b66b998b7c4dc90a7d0c0219d40af46ac72686ab0b21dd19a11b2d4a1e472aa4a9814305a79aacee42cf0fa9380e8330d22a1f8aceb686ede1c87aff031687ee13df1947c8c43400bf1f2fe836532a8c726dd7713e26c85c4702950887a63f86967b8bd223ed3ca01aabae08be8469b5d3683e12b4738420fa359174b1c43c4a9a49825b78281}
\pessHexLine{7be8a80944168c123fa5157a87c9e59cd37d3ebe3bde1bef25744697af7e07070ab4dc81c9eb42bf014f70aa07816bd01f1c71428c95c530d253b9ec07db631da6637068eb1bdc9c00e503bfaf71c67205cbecd04a5ccc3addf477971db849b385282e4506ff42560f8d5d735d774d047be1dae2b45c8f05281244d3d7e41927f37403e3b59e999c4bb2bf9b03bea6179972129e4fbdad785f6763780cc6845b}
\pessHexLine{fd6f086ea0d2b1968106125027111225cf1d9d6f4f19840ca20ad30f5a30dfd08bc35afb4b71ccf7e414f779be79d940f13b77c61006268bd337d6de20d73e15212b5dda3935231f666fee98d3120ec71d16f7ab6aaaf4195fdbe087ff525f088a679ea795f4ec3097ba5608594b32a535a7e254e5e82a8c0fe08a30b755ce94a5d273727e5619454aa7799df915e618a1721e4d60016193bb6cf15c7a88319b}
\pessHexLine{bf4f5f863122fe1a53192d93c4d7f31f5beed802d8507c0169a31834508297af7ef5cdf68ae70450dd1863dd5c52a0e05153aa81419b2cb7001a1f3df3c360fcaf9b27a18b84ee3447e1a442383036fbb5c6b48885ef71272098e085bb749b18e9c568c7a30baf54214674116e8bbe6cb7f7036ceefa5eaf37bebc1968dbe34dbbeeeb792e8fa4e549e0fa9ea449325e07cb6d4f368d637c7fa4a2e26a80a31f}
\pessHexLine{7ff449bf5b7a9846d711d64bbf011358b4ad871609862b0cdcf1a020d67c49e3d02da0b7f6bcdb35451eb49c77def41ab80bebcbd06ffe31f31f22d51cb13db2aa8bfff53cd8bf5221cdce2b2572b3bd9d1aa1b787d0b91518090f3e263e339bca739e1020082c3cdba552a4771c34467d60a3ab61d99646f356b8b1343c07602ccabcd8bf15c35de45f616c7cecf8c97683eb2d3f268149f812f7ea68c4b78d}
\pessHexLine{1cab4f7ad35b33aaf9f5429d3bb0e0a879fc0e67ae46b9e5da39bef8f9ab795087672a86150e66ce71e0a735538b1fff34b5d4cf6c81496f5ecbaa620a2954153877a73a9a605ea98e36c43d1fe3c15b1f9c9aa93abc1a9237c8c330dbb20d5231ced40a57f514d3e80c37d734b96115a1e4121c1aae86f096bd026ceef01bf75d37342c7ce7f56fff3606bd0e38eef6871a4712e676dfce296ecb6d9a6c5991}
\pessHexLine{d31db5bd7cb5157bd0a7cd4f5739512475c67faffb6dc73f504b030414000000080000002100bca9c8b2d8060000dd10000023000000416e616c797369732f515241434d506879736963616c5363686564756c652e6c65616ea5574b6fdb4610bef3574c0314102d8749d4a0288cba81e4247580245624370152b8c48a5c4a6b534b6a77e9c72d358ac2bdb5879e7329d0f617f4de9fa25fd2d99da5244a7e04}
\pessHexLine{a8615b5cce63e7f1cd43625a16ca4057b2fc420b1dbd1974f75ef527f89cb07cc093e294ab8b9e303a10b7710e4b9e18c5f2bb39079ca523969cdcce75a0c4582025081edcff0cba9089739e42ce2e8aca40562860a0d9b4ccb902e4ce2318f04a7348d1e014dfe94431934c8025aad03ad0868db906265338e1bc0433e1a8516973df28c17210b2ac8c86b389c8b92326c82a5266ac90b2bc79ced328384492}
\pessHexLine{392b20150add1585d45064a07c948033bcb26417dec0acca732492bb11dc7f104836e5ba640987feb3e1b0e971af4ac7dc0445c9251041f1122f4fe15da1d2ae126632e546247d558c159bc29b8a49534dbbf9189e0b290cef8e782e98ec17f9852ca6e816e97a27645a9cedb1b2e4695f9c16a6f1e6908d727472c8994a26cfce795259b7a0cf4aae88ef5024271c93ea94bdaea65c896448a11f705d542a41}
\pessHexLine{79a7b89be0a3ae0d1b3ad29e5049254c200b9914538cb2bd0f34452fd0dcc445e96e9cb2f37d34c28c38c34c74be78687fd618108e4f796926f095a591454fb9d41c8350b8001da2ddcd707c27056663ba702d08529e2df0d192b003f39f7e0f616737001809d32b2a44490b61c6950533c810dad07abc25db1dfbe4523344fb0b45198b5008630912daa801a0f5e8cbad568619e220db8fc2f6632ba57d790c}
\pessHexLine{5df29175011aff2608107685e2d3dab4b8c43ca271ce1e04416df1ce2e8c2ef0a29c1b786b4fa70c218c418d4796d3530e2ca522d7638738d2a7f85868f4cc9da24ef4c8f30f2dffa66be5024b3aea78d6e796b5a9a7d6d2b7a4dad5956b3d794092e47793cccf5962c0791017d9e770d0c688bfc588b7876d17d0e714ca76bf3d0882da6568617d618c5ea22d94c5d6accee7f7aff97bae0a981dadb0db6a42}
\pessHexLine{fad507accef9d515e4edb6dac6e7af6186b27a8a9d04e9333c777e68e551cee5d84cdaca3f8461901758a9200bc31c26efc9f9e5877bb0fb0d5cc3bdc19cce2f7f6c323f78f4f05ab64b6253b7b175d35439368b797bb0b5d79aedeca22b362cf636fbef12418e5662fc3654bcacad9fb03cf32af63007061538f1d986c8e0461145976d8a28264f6a29b3b4f540d9467dbbc1cbd4d5e9bc26ceab093698be01}
\pessHexLine{55cc90f3543bc58d7037a38ac75e8d98d6313e61eff0c56f6b5a61ca5dbf50f6553aa431e25a45672b294a81276b2b6c219c7e83935a8176edd46ab0ce8608b13cefe3b07b76caa521a36670129ddaf986e56556d08ab368d10ae8d698a617d537ecb826d3b087d4cd7ff903b0ed294673895e6e394e21c76466dd3c2a991579dad4b294450675862631134dab3c665a1709b41a0e871b3e1ea1144e14ec31b5}
\pessHexLine{1cb624fac80cd2101389333d7696da70c537c76bcd6a270896170742a4aba9558e1fd0ca2a89618f2db630c6b1dd28ea48ad4439f437efe29f8b817370455d826e9b5832431a63d2a8b23cdcf65c0953698c1df5d4be301725a737999047f54899f0b4c235e15bb73638a3134c231dc918ea30067a706c87024d487ca5e1d89ab9b599d635ddc3c514a069a51b60b5e389862fe6409cf2e14464264273b9cab0}
\pessHexLine{d9be1329cece96dd4850c80d372c3d3fb548d9ca081860d94689ef062a6caf9016c3349a554ece99eae6a35346b75b400f7896d3ac8fca7acf7117f901e9a0b41c8f649353d7ab0d3bc3edc7cbd88dedd02e6c762342caceaec7a2dbe2f02e645a05691846761d2414b53d888cdb67fcd8b57da6b355f79b2d179b1592cb47574d495d5b3abf9c052f70c5f0d5ec20bb962767b04b92e6fe4446c0d271bb56d8}
\pessHexLine{7e98ee632b7dc5d409a6b1d0e68e260e26c4b9ddf1ee6c008370d60b022193bc42dfedc873b05b5930bc4cbcd882462c67129dde81ba55ba225db458df756ebacd31d7ca1a8d66c24e392d23042d428685968e5c95ae0138f6c76509630e3bb522b740b4280bb18731962e0eff195deb1c45a35d886aa9e1f2fae6de46f7930f364c7514a84a335c7af8cae5efad9a3b91ed0d5fc577ada0b91d8d9650a7fb7a}
\pessHexLine{35df0b672fc134de30d231d7fed1da641b2e4b53db13f1035afff37c0083108621bc0fa14f8df30e8918bfab4dcc4d6f5d6d92bb54adb1fb7d1106d720b2d2d8fa3e198f76a9acdca6ebc4eaa1a11be8f4d1c5ae7bdc04f14d8dd9de544584325fe2f3ab3f9dacede7f6fb6b2d863a71a65491fb564304645d6b03356bcf6bc694a166df21a84c14c739c261fef1af27f1364e9ded27f1fce3df48f8f71fc2c4}
\pessHexLine{be07dffa60c5d1b93e44ec8673cddee0aca074dad937fff9d7c67c3f029c7dfb8e7c1da8e8b27d88c9a64fc19db76fb1efaf0ee505905d374338f8dedcdaec4deb02bdba4c113f1cbfefe0dfcd5fa6ff03504b030414000000080000002100e6c45447cc0600001a10000021000000416e616c797369732f515241434d506879736963616c536563746f722e6c65616ead575b6f1b45147edf5f715a0969b7dd}
\pessHexLine{bab11108a50d92930685d286d4090da26a56e3ddb13d7477663333bef5090aaae81b42423cf60509f81dfc13ff12ce9999f52d499f48147bf75cbf739d89a86aa52d74252be74698d6b35ef7e0e9c9089f73561e0963959e47d1fd7bb7a0c7275c1bd12f396835b6420e61a0550576c4a16645c10b303c4779d04cbe02260b10d680c935b3f908ac22c9e87b25a48592cdd1440bce46c240cd7535b6cc0a2501}
\pessHexLine{5f0b3e10128de11b799c439f21309838dba4c2a391188ea04fd6d5c0f9af98418f9a83a9518ca1a0710088a7b911c598936926e1dbaf7b60991e72f47eef7e2459c54dcd720e2787a7a79bd1ef8f0b148b54cd257886e6353a29e0d998493baeba555d8a018a3ae881e8853648072567f240e87c2c6c433b6205ab982e82f960500e4b7e2873555076d7895bda8e76aef42b8f3d504fd558e7dba227ae348733}
\pessHexLine{9e8f0993f7772e64a1a607acae79712226ca6e50ce1816d9c0232e0def9643a5851d5567ace670ca99ce475bc64e90a3bdfe99c85f712ccb1ac9ab34a08ec715d7223f65983aae7bdc38c826920aa3ae6a6c03ea2fea23326fb8cd54ed5259b1d9115ab27dced07ee7d31dfad912e8f1fc11afed083e235e546b31619643a9b09820a4b14c62b2f0cbf2fde7104bd885c5cfbf27f8f50536e51ce38bf7857dce}
\pessHexLine{739048dc8ba0a1b7d4e0f0722c26102301e2ce854c1258bcffdb4b2317c96978b18a5e06630919ec7d0e7a506ebc2cdeff134513a6850b342e41a3fb2738671e4a7cd9807a71ccbfe35ac1e5cbc80720559891db72f1e687db642f2e5b2597433bbaabc3437245b858bcf97153f87e7be75ab1375e4c7f48ac6a5ce76ac43597f64c547c9f26914041fcf19d981eee7692abbadd46975aa95b1438980603dedd}
\pessHexLine{bb4c80f24048e9e30d781bedab261e37261ed31a69e6f189db261f360571ae6ac13dcec4a3a560026e0ffa93ab1e8f1b8f6e039cba25d4c3fdd6cad5981619e82b2abd46051b4158deedf35230f98d1403a5ab568f0fb1da5c03595eeb843edad885a646b078f7272c8b0ab1a95849fc4b78089d8b6bea9e44112e4edc7fa5b084cf37352aba017b84559286d01dbbf017ef7e827da54af8f70f082dbd72e63a}
\pessHexLine{3fc6257ca0e45023b239e829bc58bcfd15079acfa8da59d1184cb7f3321505c2a722604469ada69919e7798a26018e996d55e332c351af5e22c2ebc0c11e74eeacc1495a16cf13e3f409d48956054276f3d832f3aaf27c883da546b6c3ed1450c58cd4d4c5d85945edce2d9c5f1a4c41952a782e0a2c82d8db495220729fc86280df788648d8015e1a0eed349805c0ac600be2808a0780b0b29c19ec2e010f1f}
\pessHexLine{34e6d2a548ff017876dfb1fd1a481ac89a0f4ac892a68474423ea5f36cb7294db92ccd75e5a2a89ab5e48aebeab79da990a45555a9327834605a963db7b4e9f28a703074a579e5bb2aa3633d9b0a3c65e3d907db0b21f872adba31f403cc92561b2bdce47bd69a20915a7a2d9e5ffefa8076c769ec81d7fc684d13e3c6a2a06ac92d307abbc600b2476cc2e110039805532c18bdbb6eec0e36c30059edcdfa27}
\pessHexLine{4b2fc1d01111724a69570f2927ce547c15bc4f6a86076c39f79f188eb3938f981cf29b758025016906ccc2915322867b08a309472f3d5d5435bc585a4ab7fa20f84773a97fc205d5a02603010b7355caa816cbf4e07be4dd1da634c8d83c190d73a58accf07290957c601d8728fc325348b24e5d9827d65977438095720e68143cdc95ccb2e5680a32bad665afe9145c75dcfa6a68fa6c393294b778279d25c9}
\pessHexLine{469bb89a055f8deccd9979e9e7708ad71ecbe5577c8ead88de6973241b40646876686e0db4bedcf4510b4ec9edda765cde9a5ae70ee76590abb7e4d0216db1a166959783699014122f48d7487b3ac94e116aba7e2bf13db6a46075c2818797c7a2eb2e76dc8a3cdc155b788ca229e221ac78cb8d671aef28f1685c9ea388f5fb9a4fe0948e630278dde25a4f12be7ef754152453b99dd52cb6ed7d72492c3a8e}
\pessHexLine{1ca6d81f2ecbd3dadb7575c1077f39db38e6176f7f037f273d751765ba82244bb85f36f9ec054c1ebf2f8eeb01abdc450362dc2741dc71a9e88f37aaddbf7ee1609fb7da416446229bad4a8ddf4efbad4e1264e6244354a4c3c5c5c57a17fa66e82383d6581cc7f898c6f13cf5f2a891a471f34c766f9177bc8925e98aba2d85bf342e3e5c3a1743c0af4384c966e0ab805d341b9317b6d56bb2b91ece6bca01}
\pessHexLine{39be29242fd05e6ac637afc238c8a6330c2cbdd598eed0db0cc9f374e5ad93aed86df74c144a40b82bb9ce3ec703cd6c054947aa2bef942eb988082ff57827c0589a8608b5c0de071c8449e0aef2b7cea7bd98a1d0dad1e1af05b3b58dbd544d838b668c674a67cc1895d302d5f88fefff632be2b2a0bf9bffeffd0f504b0304140000000800000021000d4622465f0500005b0d000024000000416e616c7973}
\pessHexLine{69732f515241434d506879736963616c53656c656374696f6e2e6c65616ead574b6fdb4610bef3574c73a2608689dd4be1442914c7450f793896810009526148aec4b597bbd2ee5296801e52b728dc1e0bb43da6e8a5ed2f68cfed3fd12fe9ecf2a197953640648b2677e7f97d33c3352fc64a5be8491473c34dfcfcb477f4e424a7fb14c51334174170e7f647d0032f56e01c865c335052d09dd2803045c133}
\pessHexLine{4851663c43cb806eaa6d25815b03ea520686a556e9188ea74ccf01d3948d2dcb4033cc204743564ac92725230736cdb91c797731dcbe13482c981963cae0e4b8df5f8fef61998d980dd49849a836341ba326cb2f94ce7a9adbbc6096a7275a8d3416f0bc4469cba22746f01997dcb25ec2044779a2c45caa82a3a86cbde032539747381eb3ec844f955d5b39c34430037d863acd8f672c2d2da75c4f70cc7425}
\pessHexLine{77c6d30b664d65ec695930cdd33e1663c1f42933aad429e97bc33d82c29826b0bedf3ae23a2db90da492a92ac6a575fec041486e084a3b5063efb1c0d9e714844d1812ce071fdf759f0d8153963e22b073f8c4ed6da777a488121c3178c4a461848cf2a89d5132413045cdbdf35080864378cc8d85c5373f76209cd0a3bf7bf594bd645ac1e4f58ab8a380f6afdf10b38beb6b107b7b3aa2fbfb30215d53a010}
\pessHexLine{b43fa1e7832f42110b264736dfd3f54da7130845f48254167d22b7e4e2eacd2de83e801ba4b784b3c5d557ebc277f6efde28765589e97789f5b24c7b3187897b70848593c32ea5e26071dedce50a4217e5defeb689c74df4398a616de24895d29201af3ed95239dda9a22b67db2a1ae545a36597b13ed319d3ff11f00a7586b1cc1039dbf510bb0b847d2fe00cadc1bb8e62e706a2c85167c5514e4e1e2a25e0}
\pessHexLine{9f9fe1e51395f9d2e0b448adb9439ba2ab95560dcd68adeab8be9f13e10ea2de11ee0e7fab5ece9bc88cef7bea9e0fe968d5539ab3f4a2cd7393e53312139e63373d5d047e6507b3501705b867a8b8cd6116045ca6a2cc18b84ef5fd18d89c29cd8a7a120ffcbc0f119226efc622d1e523230691f698745167deff0430dea7ef015439e4f4740e33e882d525731ac996464232c94e8dc300e8835dd2eb4232a7}
\pessHexLine{279558a470166f7fa7df32cacba8c4c8e0e2ed1fd1802e4e2eac3d0cf870587b69d38438eec4c598da6ad3d634caa7d134894cf2deb612b295e394019b789d1af44ecce5b91bdbb4131286319b11a479195b12201ea6b1991705710f60ca8446eb94eed80c530bf4c6ca2af1126bf16952895305364ba65e0a5af21c6b0336a3394d1539a6c2643431a83d7c892cbefb850a493a22b08aeab082bdebc086c5b7}
\pessHexLine{3fc0794caff3fbb378dffd6de05f5c7f0db8a30ca2f7288096c3520e95c8360a182dd4013b3cc682dbf5a5bfff2405771a18f0eacce163bb41705dd4e2c8af0108665d1aabfc38f41cfdb3f8a04a39f29689fb5ac7b36a78e6a072c95002a49ce63ec7269dea93e62847ac4daa990b83b59f308fb0d312b119b7fb2c6bf2224abe4cea32c4769fea6e3052284cbb42aed1d08122cfeb20efdf7b40315361beda}
\pessHexLine{0826caf3a88afff58a6b587cff6b6d4cb321a7b0c879484446cb5c3bd1ff68040d9f0e96d055855cf51646c9bc611def81be8457c793924f633a8388f9c0d130f0b7af233d14eeeb7a90a88b1cf65155ad8d69623755923a20e3d591e886a5b6210c1d26c5729a7db859b66c0d37d31cc0515b5890745c3175dbb222b9df688a85c912549a791dbf4c86bbcb35b7540358b54577aba2764cfa95094f5596746e}
\pessHexLine{9e98499427113653ae45f8bd47e7b252bcc5765e614253c9db6c6754d454856f26870639a237c1e2a7bfd610e3e6b15d1da4106e76269939f4fcd1c5cee94492a2ce3cf67436e8b6ef3affb268e66d5ecd4817f2e5b2213cb65146ff020cd86420d8d0bac0a2d567870d9b44559d2e2bb4aed320603273dfddff96fc0b504b0304140000000800000021000c16ca821c080000d418000020000000416e616c79}
\pessHexLine{7369732f515241434d506879736963616c53657475702e6c65616ead58dd6edb4616bee753cc1658801455c5529d200990051cd74502b70bd70a948bc04b8cc89148849c613943cbf65537ed457bd98bbec13e999f64cf991992239272e2a2026c8933e76fcef9cecf302b4a512972c2697e2b3339fbf1f2e4f4878b147ec7347f4df9472f1ba338153cae9862efe83a67ef45f5d1f39e7cfd0fb2ccd8359b12}
\pessHexLine{596f36d90da1b5120555744ad6a2e6094b08e375c12aaa32c1a7242b8a5a213f29b36ba1484c4b5557cca33c21289b2319111ba25246129003ab1b56311e83a4f5ad5e8e455166393ca734df9082561f5935235f3ff1382d982c69ccc8c5d972d93b569d6c99f244c938b940d52771cca424a7a2aa588c5a070b97e00978acc126be3de3b148e0bb5df836db664ab68f27e6dc821b154677c54a5a81a1fae907}
\pessHexLine{91d439ad968c56717a491523df653c53ec64cdf28cf20b91df7251643427ef339e88dd292d4b96685b8dccb75cb12dab2e6b7ec9a4a82b30d7e310137087f5a934867b92a94894da9505bd79031ad59a51b076fefc083f3d824b167fcb4a9592a7b8e7256c43ca2a2bd8499e8b1d05d7139f9397e4fed73f03f2f215393e9af83c9c07e1fc85a6b5f13840edcf8f277cb2088fe18f0724d40bfe62c28389afc5}
\pessHexLine{4c16016c76bf714bcb6d8073d88ea3a3c97bc28177fe7402ec472072fe0c97408a9161f1352ec123ae8ce72062612c0b9f4efca7212c87fa9cdfcc1dc148c4c367a0412b5803480e4acf99223b3415381b653b74c10bd405428f1b4f6ac73c3304ffc19df90bd0b3038f8573ad07225697dfd15889aaafa5172b1e0e02c2c3115f025ddf3978b6fd0371cf839413152b8c0551093005edaf6d72bb66c139d7b7}
\pessHexLine{f6d42b7cbaa65586b88c7429b03be7da1f5a0eaca4f41ab2d511d83b0ccac49d486cfea981b7b2c0b3aca70eebe0d87bcc08bb95c5e12a082d0a5788c29583c2558bc255d0283973948c38b2672384f0dc4072d542f25c03d28a7be7dadc0fc1b8b0e7206b61ec35d83c0f572e32413e12ac0c2ead9ea5a3673faa234a42c0e4aac1a4713238c920f2bc43e439fa6e0e1ad80d04dd9172119e8667e13b20597a}
\pessHexLine{5e1378e2ef2418f17d2695c6ab970b28c5840ba5db01f92ab9fff4f357e4d5bf90709633be55e913f0d9806ed7d02d0b9ae7cb3865504bd96c47403eca1830ac1b06dd66a0949256816620bb31aea56691b0c83a7ae7346ddef9b005bf3b99f7bfff0f8a03f1656196655dcc6476c7f486ae689d943b205932855d43e201f6cf1e98022cb1abeafa69cbfe052606b624392b4d5f711867712a8464fa6841305b}
\pessHexLine{786e61be1418055b8fdea24c6c9c6745a96eb5d088b3c68fe4ae47354ae05728d14f4c07fc70859b77b3f9ec9ae6a81c4bd91ec54e133914de7e7d7fac81f7bffd41b229f15b01a70200e6eb50bfceb874ec016f83415900a1598b9ba562e541c30962a6354e17361c72d01c130c200ef77c8adcb0b47f0eb3085692fd21e0d464fa12e5ce4a3b956805edd14096a9bfd090459548e7d05ec6e3bc4e18788877}
\pessHexLine{1519cd8a00522f3b0b116ffd863059eed5668a4fa3d0692a470a24640ea234e9bfa9b24450b5c17df89c64d7a038920c26b0d9ac2d6d1219a9463e70436b6b1537921b8148a2256092f88e0a58533b019a76bd940db4946a473eb4fc407445a822a9de3225299da98a726ba6ace3586b816f745d6be81bb4a3196835c8e42c66598e135e4a5b3f309a340617758e92e0cb88ee9ee16ba3c8e2084e1f90370daf}
\pessHexLine{a2593ee435b4cf8c089a24b88c5f55b64d155835ef5c89ccc3dc375d58d75d8276c290080d199da64f1d8d1be7f72181a52a0517530d9825d954a2d04ed4ec7b4641785d9736de8c82006d8d53cab7eca12a45b124a016df191c83091acfc1df501621c082c3293ec8297a7c8aae9ba6f4aa9b3d9a91df807d9083287d38f4f4601f7d51e5ebc80e52944861cb46132d9d287e6b66d50ce8b6c894c16cde90ae}
\pessHexLine{0f919a326949255cc1ac57b07dda44883878a609f01dabc414ff61b0a6055e2f6a39155cc75de7057d5810c6580bb1bc9a67dd825f9f530327d2fd503bc06c495b1f960dc22d6234d82212b5841c0940650f4168bed86039b120e320b3857e7affe9bf5f9a76f3639dd760adc3fde910f7a01eecf3fdf208ade345400b0db40d6d72f6721db0b2b619052435df887c38bbc24ee244aebc1ac996944fd153f8ef}
\pessHexLine{13fefb659a025ddb2964d1a64fdba14cfe8c342ccca0b13bc2e37348fbd2966d20d6bd3632cfbd96fb1750ae116ac7b2aea31c3a90b94e8161661c6fdb891ecbb1dbc3bceb3428e8c7b1fe41e09cc88f73069c18efe958bcacb000268f2f11871f0300e087b28d33a1c15ed1ee675c5582643a615c8e6eb4897638227c66b631934b0329f3690af31c468a4c7d6f02323efa84df4cc637860704b774b6622fb6}
\pessHexLine{43c47c6a7f2caeda6dd38fe1c490e9ec2718c06e4905fd35687dfccae009d611078f2f2eb12e50e8195ba038620381dff831ede7d910e3d8c304bf8e2ad00bc37f335f20f4a89422b691c7bbbf2e98b031253d8ae6f5c3557b31fa922202bd5ada9b8cb55f2751738820e81ab2533dfcbe68709f28d816668f340e0e57d8082b6ce0b454338f9a8af0e8495577dcc1eb03a75afc8da13414b9d8eac6b9f72af2}
\pessHexLine{7d96a8144d9bc1f6a29d279d7cb0a963d6072eee6af4e73da033d14e5ead238685bce79411783528fa1cccd04164f9e0d3be0800947d4b75d5b86d97257052ffa67d61446e74ec6e266e4846c1b287e58700f83763fb73cf0f60df1934ccc1ed90aa75c962b837febbffcecbdcb0da0b61db5fdc975f2ef62d149ced0750f05783bdb87a30408f796eef914dded9e8b853779b9277e8a9bd81c2c956b3eb9496}
\pessHexLine{de5e17f5e1e4e4e3cdb7cbaf3d368ff104ff0ebfd8ff3f504b030414000000080000002100042aea4c640700008212000020000000416e616c797369732f515241434d506879736963616c536c6963652e6c65616ea5585d6fec4619bedf5ff1d22b9be36e9320241408284973742a9d46e949da23f528ac66edf17a127bec1ddbd90f54a92a08953b6e1097e50209f805dcc33fc92fe17967fc99dd1c688936}
\pessHexLine{89fdceccfbfdf1ccaaacc84d45a75aa49b5295d3cfde9c9e7f7a95e03914e9755df0ea44eddd6464218c8c4ef522956fa488f2ba9a4c3efaf0477493482a135e2323c3fc419a0d091dd1cbbc364a1a5ae5e6be2c44282996322aa9c27e1156b54829cc651cab50495d4db02da25c93146142b191cb5aea7013d04a5509e91cbccbcaa8b052d8830f73a9c43ce5bf85a4dc58caa2966539a50f3f9a68914927f5}
\pessHexLine{eae2fa7a6cc3242fa4a6cf6aa1ab3a3bcd8a54410961393744b773443a4fa5d0e7ca84b5aabab3ec8c863666ca0b173acc23a51723e2dbce1bad28114532ba58cbb01e8abb86f7c231efb74a47f9ea5c14858caed4435e8d28af44fa20cb11e986fd53d2c75297f2345de406aecc6ee02ec7ef0a4fc6edbf96c284496bdd60e14685f7b22a87a4376d9007b40b23cadac821e90b91aa4854adb7072b8da68da1}
\pessHexLine{af44243261a289cee1afaca85d544b69433d296535cb0beb994cac5f41cf6a2e05343afae901ff3cd900e53e960532e667bc36298c7a800e94e6c86f52baac8486ebef72a5abeb0a2b67aafa4286e4693aa6c7dffdc9c7bf9758db20a5bc664d837832a1963ecde38b65ad1ec80381bca35f6bdfa7c7effeee766315e4a079a9727e896b4d333af92599381dbd3c7ef78fc9e44118652dfecdd2e9f015bdbb94}
\pessHexLine{5f4a93d3f2b65ff552195764d422a9b0edb52a2ba7af17a51421f949a6296932ad1d5ec2ec96f4f887bf12eb38712ed079e5b2fa83d328321fb0229c10fc82ca216f797cb2f46920ab61bf737caeaaf2f19baf2d07abdb34957a51252fecb1e665576a98174af6078f0e7eec41f11787feee56ae14bbab4db8be74585d6b70a3c5ce59a117ad8c3da53a7dcbbdc65ba90889627cfaf79fe92ccfd3c9042d2437}
\pessHexLine{32a3906bbd153b2b5305995ed6b9b6c693cd1ef290cb31bc0c0eac1d32c1bbc32273f39132042178b54be4093c3ac590516e95b361cd5aca6c2ea386e748fa799ed699de13116b7f66439e2064b56508969e7717acfd40f881b79a1e06abe9914b431fca9d349b544c824ec83b08629196d2e7dea9a9b09da869db9f6854a2e56f95dcb2923531f3ad1facc04be2201da03468be01db3015a59d22784e25b4e3}
\pessHexLine{951f60098e439e5c57b4c6e37c330b45896691b0f3bffd2df438a62f3fcd235a06b49e1e4e0f6106325745b5bc44c727d6f4f1dbbfd9b523ac1df05b63f5da52e00a55c9d3b94c95d09f6b15e7269b328d8b0527478ec1c97ffd93f2792550eb28f26d90e05305491c2402e5cb4626967d221e242521d47b4f04c05af63eec7cd79d976b9c5fb302de13a382033f788fe64d8b723f57268fa6ec41af7b4ab694}
\pessHexLine{543e2571b3c9ace89d5cc386db9610a793762109833e1d679824e9062d6b5f5ace94bee33e0dd5ff5b823a4125b00504886037d77acf0e6d1f48d0cc662a973315c7b72e30d66900223639be26a005491bb4bcbfbc370843b7a3a7a3d16e482e1b82333769dd2263a525477ec30915fc6ad67db879bb4d5044ae81680067f4c29c9ac5a064b69ca3908dbf2899e5b4dc64d9f73a76f4438e7def434f0ed8f4e8}
\pessHexLine{53001e4640909ee80033f6b70b665f9cb6b33da91b2b9419216767889a4d90bd916f73b00410ab7a858dd43601285977a93d30891a8b105340806959672c65cb73d39966a76c23dc25a6b539b146277d35a355f09f2357d1fe4081a626c6763856e3cae9c7f4bbcb5ccbaca836e4fd4f73d5bfeda6fdf3537408034a8ba18fedd426efdabe3d658b7eee0f8e2429f66381a1c040066304860b508357c673bb3f}
\pessHexLine{7d4f059d35a36f67ce562a93eda00df3442266d50d68c03f250af67ee74069616d7bc4e2b04bc1e56de1b503bdcf7b8b1a79b6a9a0bdeca21289a6d8b12f9a8bcd99a5eee3e7bc0907250e4f0cf96316ed688fd78ebb675e780dfe78f1933df8c5d47a64677bfbf8041d5b011c6f7161daa35287905a7033526aa830105e41ad4a74d6c3172bee752e50672d788918d8e66605a07d1de262833b16c2e30ff1c9}
\pessHexLine{0092f094ed918dd7821646add628eac2d8a18ea6acdb7b5b33ec7bd5230cdf08e3ba32b5e496136cd1749e85285cc616b191d7e0b7cb3a93b8fe59abccb4860f05ae200651b0ee16a9bdc75535dad4d029030fb795bdc742c66b6c1ddf9a74f43215e88fce20979c8de7d865d4a5189cb70d22c642fd48e13ef15cb06783db6e7bd3fa3fe36f2d1a993b72b3b733fabab8dd0e9575f5715d60d01a917293b3cd}
\pessHexLine{ffb9993e2e92a14a815548bb82eeade5a0c17a63202078fcfd1fa9187e99d05d7d6df366c5ec90a2c31e0a6e1b6df7e1f267946c946b75eda2e66624adf0ff8865590861a7c6f11800bf4196348da837d84e3780ca138b7c5dc18c4e7dde24e6d3933e42f01a5042187b799c66a2b0e6b2616e886edd371d184b778108e60e5eec8ed803fac5cfd16b2d716e9f2da6ca3550cbbbae6c823e9331d6028b03b37b}
\pessHexLine{80c5bb8ba50b92d0e80d328d03ce9419dedce4b64f5c0e534b472a5872c0c38f29f6c191585870a5a6fcdfa1449b543c0e219a7ff77df5f21f504b03041400000008000000210006881836490700001313000027000000416e616c797369732f515241434d506879736963616c537065637472616c426974732e6c65616e9d58cd6e1b3710beeb29d80005f6c7512cc96edca029e09f1839d486623956d12011}
\pessHexLine{a8152511d925575caed76e51a0288a02bd16e839971eda27e8bd8fe227e90cb95ced4a6b2768023b5c7238f3717e3e0ec393542a4d0e058d6f339e755f5d1c1e9f0d97308e683c966a76c475d6e93c79fc1919f1248f35154ce619a1712c23aab914642a73312373a9885e32920b0ec384a44b9a31c232cd1323b6d3c1555d4832a79106e185a2e932db319b3216339cb45f497e4328a89c4abd84c12266a570}
\pessHexLine{973c7ed2113461594a2346862f46a326e0a37cb660ba235326885d502ca58acd081ee55071bd4c98e6d15049d098905739153a4f0ee30539e5826b76386531a76228e35b21134e63ab6bccc54c16c7344dd96cc8afa56ecc5cd269cc3232625445cb17372cca8d5f863465caca5df2e83d033f1a65e779c2148f46344963a62e58267315c17ea3f8308261e6808dccd2315751ce75474811c924cd35da039f45}
\pessHexLine{68a693313d91a9b198d09b9700424f19d519e90f76f1cf86c0058b4e580a8e3dc0b50d447376a9d0b3ce2fe8fb176074c6c5c24d0ee96cc666d5313b9d199bdb688f4c543c419e91bb5ffef0c9b3e71d4262a649024312c925534ce84b9e304c2a228837083c11f67dbf942b50cea83a616014bd3703a40911203008403448c2bda00807616f77d00fbc22ecf9effa246c46efb54dc10a6277caf59149d2126d}
\pessHexLine{9682ef148def056c80d8cc13e5d4354eb93cad6615ce02ae7df8aef9400024cfe6f9b1cc3448343ebcfe6e701dee85bdfdbd83c0bb3687f043af87270a9e86bd70efe9c01dce0f0f82c2f74330400808a010baa017eeef7fe98402af1fa877fd107ca2601ec4fb41617ca7fc0e169e542c71a53931d5334921c7c90f737b7672f7ebeff8ef8fc4fb16668cb7a06ae6e01363d84d78f35cc0e99e7ffda91ef7e6}
\pessHexLine{44f8e85932bd054dec06fc60196322e79f8335c01fc261eda0171e7c518dcde1fb61f905f366b0b73e8f0b63fd406beccd203b0018b42bfcbaa68a631d4d0c185891534db920771ffe9aec8c77ce7746771ffe36317756d28a1432105fd26b60a09a3de0199ad843a3b1ea88fdfde02aecf576dd9ed3ba7fd759d1d88341ee05e72ec8e76590f77777030f94f9c1107c03be08ce9dd68b9ad675903033fda6ea}
\pessHexLine{2b9bac66d359eba6870a7543d91e1c0d700d101502ea39cd27ad9ab74bdb7bd898d8b07716829d328aaf71a925a5af1c8697f5e0ac6bb3a170600e70069e3ca948e5c4783b7cdd92ae2f43ef343c35f53baaea7754afdff1ba7ec755fd8eb7ea77ec423baeeaf7c2d6ef85ab5f0f46c08c1d97a8c45b399e7a73cebe634a92d55b4367368b8cf7bcd4c9784506c36f38a4d69adb6a57d2a9d9949dc3e57ccdba}
\pessHexLine{5a6a1a93d4c66a021ba1bc4991756326161026885d1f542a96f159cec68c2f96686cf5ecf9ca0731400975a16bb8081755995a7893a9c127eec3e781299858dbbcfbed4f8cbf9725d06bc0caeaabfe3be1f8a876e495635ab8eb239ee1352710945150a7dd8a034c762cf1d3bbd721aaba965bb41b08ffd3557eb7ef20bc3710ac7a3c4781d98f6e3047b682b998cb182e2ebca129c8d9b2a19abcafd273d905}
\pessHexLine{7a1260637a4b64c216b4913431de516b3f77b06d8b8980789b8ee091b8fbf9a74788da8bcb2384aa1c6c0ba74e78cb27b0b025ad2ad5b88c54b42552389148b2f99c471ca8c0741df69c2b821621076017b620a8c727a897c0b9ec656eae699bfc4755724d4dedcbb8ccfba26c648977410b6c05cb28c7b260d81d220c1bd44d1c473907f77b8a16d038f15421fe11fcb04d504725aea9df457eb3bf21cbed2d}
\pessHexLine{8c22cdde6303f1c77a25e3062446e3c9aa6302f22ba832378e5db26042d7acd9738e967caebb5c68a62070cc7555618390ab1eda1655626d5adefae8650f3b40d0a1a99a9f529709621c6ecfa9d075540deb1ec66b54ae9417852d2083292de35f92ea3ab869d9eddb523e83670406b602003b08f64ee822f491b74e9d15ae9223c8eb3863e1f6bc5639f35b3a0f4b6a0d8a3201a805b61971a710c9a9d9a198}
\pessHexLine{a335284ac41b04119779005185129d40233e51c82fa4dbf51d695457b0501bbbd5f6ee98cddb37c77261769b47d431bc3b14d3366fa07ade43dd2cfab07992f1ef1959f98e8050334ec152374955a9d5e984f70e78c3c5e8105e3f5ce73356cf878d9a4257a1a3a8936d3aa962c7769dcd6c30536b45dbc46fd2d8683524ea506376e1bd84860d16fb2a68c5d14e620ec7f17ab56471a3cafc1e52ae6a937608}
\pessHexLine{5c55becc4c1b937581850e5d6a1abb8b488a857250a19610e927d58e4dc0ea39d37a9c6d4d6e438b71c0dda05db25d4453346ab61262dba0b5335d3f549f710f1bf828df3638dd7cde58e096bbcd5e5b9213fbd7af5d8d16aebfbe531b75d9a8459099651cd2558a183d02af7c682c31bb6dd160edc0f4bfffb4ae40cd591e1c73bd2cc9729296fc66e1adb609dd160b14a6ed2eee31698cda6b7fd3e816885a}
\pessHexLine{db55da8b1fa48e3232a475ab7a88376a5bbd3642b76facd670f8cd4379497e63ed82f6d6e081a82ac81b5dc84992c76fcdf6768760461a3ef7edb8e47006af3df8b9ff7f8ffe03504b030414000000080000002100529e7834cb070000b814000027000000416e616c797369732f515241434d506879736963616c537065637472616c526174652e6c65616e95585d8fdbb8157df7af601728a00fc71bdb3393}
\pessHexLine{749a643193cc641f768c899d8e81063b062dd3b6b0322553b29529fa50147d68fbdee7058a026dffd6fc929e4b5212fd31d9748c4412c97b797979cee195e25596aa825d489e3ce471def930bc787b73bbc47dc4931bae7e12ea72335b88a2d5faf6d9afd805cbd12e9ec572263281ff64c1b2347990e92ae6099ba61b3963f354b162295894aeb2441482e599880ac5935684fe4228964a3d2017093ac48c4d}
\pessHexLine{63c9d503cb9488e23c4e65de66b18c92cd2c960b382d966c16a3afa0ae0e7bf66d4bf295c8331e09767b351aed466de34d111f331d4a645c619aeb58c685b8988a24e6f2b6097bb059091547233e171f1539fdb0e1b2d8ac2ee4221157324a298e964c25ad6853f06942b1eb705ab928266946b76cc53f7f2fb82aa6821739eb9d3ea7bfbd014311bd13191674467dad999833c4c657973a739e64e7ecf12fff}
\pessHexLine{f0d9f96b380864d8ed3ed7832485c80b6476674c9fa6083cc7054cfcfbb3d09bf308a36fab8ca2bde7877dedcb74bd4df362c7598bb16e2ff0ba4133179c85a7a7bf09bc9d26ff1ec34e695e7ad89d1d7dbe1f9eb83ef49c041bdacc9de811d36908277d5f8fe1804b5c6c66623facca18e38f2e2c94f4734274ef2be7b4977b090e9a1965f822d4436e79acc6f10c3be451783ef39c41c69581edfe5660f46e}
\pessHexLine{9e9c7b3fec1a4b4b84fd058225ac2427264a699bb6d454cf56b5aa2a7578de41f4ef640ceaadae3e8b684378eb2c7821ecbeb09068597235bb5df25c5c6dc1dcaacbebd34e62df5808970c79f11c88c870e7c1238c9c065b4246f72cf0b61a0f3ea14b7795c10b749dbc80cfd276bd0ccadab707131a76129415b64a8ba85ea0ee7b611f17b40344bda0d4fba0707b127868f569335b508e5489559dcc492340}
\pessHexLine{39b2aa5705b2d7b97efcebbfeb46935fb7a5d925b7b54e3a523d7db089bfa3a72d573109c0446b1d7a967c0b15722676e840d6743349e7bf263edf693e5b9b8163d344b16362e97d6b398d9cc2836f986cbd5c3b5e9c8dda7163683da8123e70294c0e835bcbda41e575e878f5e61bb08cbd7ec30c21765cdf191c6aa30bc7a821cdcef0618809fb3ef1b85e4c7887df003f6caef5f4eee8f4435e5aa5d67d79}
\pessHexLine{47f1524bf4650cbd3d46574b2fe644e05d005843a4301812daaa19c76eec1a24bb7b175c40203cba90f549e8bd0b871af343c0b28e7be4e2cf85909b2fda80012982357aef187d2d9f0f96a5b3d933dc3279ed862fcfeafb8aa22f71dfb3bb1ef66b28de1ccd77942e85824e7c8c5726c58e54ecc1e024d0b39b287c67711f8e7afe65293ab27308bcfb32f06e68357d233637404e0f2bed9f9cd40f66a9c19d}
\pessHexLine{1f826ff73d3851621e4bb0fee7ff7c37698fdb83f6e8f1e7ffa25d7c065f9c09de871f6811d7e175a572a34ae5467b2a376e546e5cabdc180bdf13b971c5b9712d72432372c34ae40c82b4c40d2b89ab448679ebea9cf83410bf172a65eb1f5b90bac27946a9546ba2d61e945c8af8c05695b1b7a4dbd5e3dffe25f190af7892e079fdaa778fe7731d33099c162cdaa4097a014538c066793deba61e97d1b85b}
\pessHexLine{9e099c94729696d75a77f2ce54f3f0e08036863fa47c26ccd1aa77bb53c78a559ebf5efb70db656b0481305d1195a4ccda052309789b8af93c8e62a08694ce71931db3ad045ca371b9a6675d14be4535a760a6031aa7eaa74e922e7a13087b1eff41208e3fbee9e0f89058d080171d6a4467679529a6f357735e1942b2f722451810a7ab2d4f365c1356f7a114642836ea4800c8927d7a7af844ac273a163e03}
\pessHexLine{2e015c6ffac066c82689297bfeaae7ff68bccc13aa8de255867a3a79609f9ece70fb4b793bd66922f998163c69ebc9800614b29d4ca5b349842abc68e7cbb4645ef79c90a173f7fa39d64751b531b878c8442702c727e05e9b32a8975494298eebb2adfdb7add37cb3b23e6d83b6dbc8786be6ce579b8492824bfb09d4b5f740d76e3040c9d2ded546cbf1abdfbe6148fd82b7be4424e30f9b5f524df1438c23}
\pessHexLine{d53049369cc25d9977122117c5f297a8a52973c00cdd5d9ffdb6ecacc8809909cd4e19e91001f272980aa439de0a8d55fb3e51f9f25c56d74113bb7b5565467f4edd7e3c18b714ac018ddd46fe32dca5d3826302282d6f4f21b234c491a43573275f1a22553c922880ff9f5c3474dac8799accf66d9f4c8fa92aebd1da85390a08a6443a88005d54bc581686fec75b099768359779c1263691ba1330a74e7399}
\pessHexLine{5b8b7c13455a637065dc676738e826be366c4e2959b6bf9b9823ca2eed2bb6bad91998cd6a55683d951e5e50c61ffffe4f8c58801f0be51e3b09bd6534b06f25295ec198841ee817d96fe4e39ffff48d3e1c12bb9da1b2378783b36af001fed171a49e375f1176b98491a0d7654dbe586e7565912615cb2af351c117a6a8c8192d834c4d5d811bfd9693e996faa552bbbe64b61f25a49e18ab613409c1ae7e95}
\pessHexLine{d0be2ae0356097497b9e58b857c2b16676b8def71dec743a7e0d7dc7896acfd5811375e844a3c9f5a1e90379254befab0e37ffeb8e3694d24872663f9f5c5485b5ae05d747d34809a78c3945b89bb21a8cc77d56ad06e3baa971f484f26baf46cf6dd465aae83c8e9a234dbf2418d81f0fbbd9fb7a01e645fc68f0c73d57c13b47a9659a76b5f7718137865f7cadd1f35a7edaf5e1c5824e1eac72645f3176c4}
\pessHexLine{52c7ac1759ada5f982707439879e2a83ddc97996a1caf08ef0cc32169834b86a44e770b051abfa8be09e56554a24f06a8d7f4f7fddfb1f504b0304140000000800000021006ae58b9c240800007c16000024000000416e616c797369732f515241434d506879736963616c5374616765526174652e6c65616ecd58cd6edcc811becf5354160840ce4823cdac9d04637b03d9f1428963c72b191610c3267ac89e}
\pessHexLine{212db29b6a36f593d346c8c179803d067b0990e4b5f424a9aa6e72c8e1c810728a80117fbababa7ebefaba9a59516a63e14889fca6caaae90f27472f5ebf4df13e16f96b61cea5795e276b6947d94e49234b6164f2079d29fb7b95d94ce4d95f64321a1decff028e92c4c8aa82ab2cb16905422520a0cad43a9750eafc46e902e5612562ab0dacf027f21caa3895499da3127c73254cc2138dbc94a692788d35}
\pessHexLine{dedd4065c55a56a015d8544295a271b2b2389ed4b14ca03472955d4f61ff60a44421ab52c412debe3c3dedbbe89dd3a554d0f3c83dbdd02a36d2ca33f2e04c9b73f7fab54603853995c2c4e989b012becfd07979b4947926d4dbd637a7f82c5389be7a21ca52266fb34b6d7b6fde89658e8e38652faf655cdb0cbd7a5317d264f1a928ca5c9a1359e9dac4b21a29344917656d691a543226e951256da44b9e58}
\pessHexLine{88eb63d4659752d80a668f0fe96f4be044c6bf93a54d814647a344ae40980202050bb8fbdb4f212c9ee1c364168e834728313e03350e7e43973064e9548a449a9d1348919af07f272b1c0c9e67684e6f8257a2263891256d169f4bdb179a8fbbf351f2904539fddf3be4f4e51f3dfef5afc6c1fc70ccf6a041ed3268dda3d108e1a28d2cfcea110111a73fd7b54a30ed5e18152d6f4600399af39e9e2e85c928}
\pessHexLine{e2d19204fdc82b1a396315f8261597128e3bba2806a4881e23bdfa2504ef37217d45017d85e10490d7e8c750ec78721c6ecc75b1d936d747ec61e61e6f82deb3f9a86b7327d83ddb8f2768d50e63e7e323ca496b272766dbcc6eb6fe675b072b6f32fdde65fad8a7b8d108410eb820fc314366608004170d543ebc917f9646c3c5c78e38153e8e7ff91189eaeecb17c82713b387f74fe102e75605f1d3022ef0}
\pessHexLine{79fe29c8a7b9546b9b4e8cbfc164e61a490594b6824bed1b7577fbe337f0ec3bd8213d104eee6effda173e981dee14bb7562e66b62c4be2cf64e94b2a1e2e062f10c5da1b0d06af4ef16eb07adc4d08d46998af33a2196c59c91b723a431db891564aacd34c23b222ea62c21583043d0c0e74ffe352ec4cbdcfdfd9f5c0db41006f65f0339e32ce9c93540618c565c4accbea79270e4987b8ac4ae3ae67ae934}
\pessHexLine{27e966278930b5de10561cbc11162317a11191c9d6a985e93464f3031eaa700bc339115d770b87536b84aa70d1b05dd26c2fe97d1a2c99cbd583576c64fb0bd66aa5f36410448c1c0ec65a55d6d45c6b4f9f7c076b7cb176b7ba906b31fa5a4e7dc5a1f50be01da69349c3e969d8b49b21bdb4225370f7f3bfd37c2f35773fff8786faf8a0f917bd4cb97a26678b3a27efdd051d8e5c0c5c00280e94d0d474d8}
\pessHexLine{d0bb1ec5d41f2c20c0fdd7de9472cacf04f69063ea00d5dd3f06c022a850c50bacf77c4f3cbda0e155adb0ea53aa1eb258404014322d6411d19ead92c6ceb497ff468f79b81e07a99e2291af20b8aafabc9534bc15a49b75ae2a5a88ded17082ce927fa1af45805e5482b61dab20213eebc4a6cd328f8d91dd7a8102a06e4a21349bb8330b7b4d982c86d2b4d415e94d1bb0fe36729c5096b8196022dd5b9fdc}
\pessHexLine{ed9c07bb4c099d6ca9af48962e2e5ec1f20612196709e1f4f0e91c174d425750bb6b83871ce050915e45f2829518ec46dbc8c7dc8fa1c6019a06c8df15a22bf8d09d189546277bbd3718c3fe8baa2e3e3e2c460d4e824d856e5554dfff5ef1b6f6354a4555e9788fea0b9f86a17764197eec44ed61651a30783dd7626551889974c2d08f7952c46ae98cb51958532d77e2dca9e22ddee9b0e6b4280d3fe736b2}
\pessHexLine{579a6152c97cd528adb9391dd0accb7683d580c79c6be85844263511e321d4fa1184857ac0bf442c44828e5cb7fa352e9466774465d9a5f4c706b9ca5df33e5d1233b530f32d5dbb552a9ef48edff239e45e515ff57e02f634391dc95e5e4a759ffe6e2f764e4f03e4b7ac447c74fe7552ed91f290ef59cf12d53c280cdb0b4ce6b84413c50ee61a46c01395bc26699f40e8d7225253d0c70cba14e2361b42b4}
\pessHexLine{e931d0d09df842d946c8686d5b810b63194f8836386f5d94787025629a6177da88c1393658ae6f1c78f638dca21142304ab9fa8b53a1d6e4124d1e847d0cdfce59ccc1cf9b90eb35831eaff316f0518bf5ede27116777990eab0e204e121d56fa8a46c776a1e37a9b96fc11d4dce0fb550b62e5e5ee3a1b66a8fbd53046f6d10b8561aee6371f9c8500d2151c379389d799d1eebf7b9d294efce5a40f2a7d0b6}
\pessHexLine{81a52a73ff8341cabcdb93878136da90c3b06c5de16d98e2607f1fdea55905beebaedc970c49aa65b2f9d251e25d56e1627b20f945a6dcb79098ea8abfaad06713abcb928264b30255215339e10aa5247f07e99dd088f19a6f268b66332317e6636e2888c017d09c4378a43db8f0f02d0e9bee707bc099f9cef6f3a665a1dbcf08e0d27f5d215005f34f9b839327c820709f395ea04715ce18a3943fcb13cebe}
\pessHexLine{c543de162adb933f5efec13d4d838cee9993662f48608c0720ba7e0a82d98cef0e1e1d86ffe71d219f85639d4a83e88d9622172a96d83cf0497bc9e720a65b6e928153c709fa0ce9e7d618de3ef93c4eb53de8ed174df8860dbeeb00a24227c8ec08977b3b903e45c28914b92ba4af2dd7ddeef9ed64d66143d627e985d716398554a3644ca4b45272bd6305824470b8592772a85479a6f0b88f98fd80ca9ad9}
\pessHexLine{0323f667dcfd341d002f85cd01bd73adda714b43585f31ab8e5cfd6cbe4a0481d7f753e83da38f143b1ca66f42bb911936cc0ab0e9be20e87462d8cb3a2f1c0039f6d45ae18e97210365f6867a2ff7393432f4adb2a9fbd02b866df9ed67efdd33fc3940788aeb54d81328eb2a657c3ce1a67a34422cd3effe8faeff05504b0304140000000800000021002e74be5a9a060000ff10000020000000416e616c79}
\pessHexLine{7369732f515241434d506879736963616c53746172742e6c65616e9558cd72d44610beef537438496159c0a9a45206875a88c121e018db401594ad1a4bbdab09d28c7666e4ddf529a152a9ca2d979cb9e4903c41ee79143f49ba67a4fdb7031858a9a7ff7fbe9eb52c2b6d1cf49528a656dade8bc3fea3e707393da7a238c2d469d3e9dcbef5191ce708698142815455ed400fc011e9472d95038343691d1a90}
\pessHexLine{162a83953098c1d9d47328e1e4398211ea5da756d2093305a1327f66f01c8d956705c23b9c82aed010b756407ff91c959306a11259c60a057b08b76e779428d156224538d83d3a5a76fa619d0dd17548978270d03af4a216cad565bfac0a3920566fa92106a625d2238ef69134692d5d4bdb13992885c91af58d42352c7057a53a936ab8445c91f6b4d7dabc0bbe37d4235d9b7495f5c087bc3bc1b4669f82bd}
\pessHexLine{d752657afc4854156607f25cbb25cab1a03c5af81695c57e31d446babc3c1615c2110a93e62bca0ee8c404f96399be4367174941a4756abf2ed1c8f44850ead01ca2f52edb8ed2147549edc0a6c152bbb07a8b2ed1954f6529267ba4c99da120fd5b5fdde13f2b0c87987e8b95cbe16b3eeb54469e0b8750682a26359b754251b2e8c3e1c3571029d886cb5ffe88e9e331f5de94e28b1e4af70a535044dce940}
\pessHexLine{4befe9c1eea896e7101101a2ad5315c770f9e1afc04da744ee362f4ef3cba05690c0ce376006c5d2cbe587bf3b9d7361a40f342ac090f967d4f3c19568d43af5761fdfa0d1303ae984009476a1ab6ea8cbf73fdd607d51d12b500d5d7ed3340ff11a7376f9fee765e6db77ef6c647b1fd8cc756c656b3ad5391a9aaa635922456e819d82e88bcf237eb8b915afcbf65b596ea57e9619b49602dede19c5c07960}
\pessHexLine{4ff9bff71074dc5d57f1b455f194d1a29dc76762aa0948ae550551aa2b89c1cf3878cbc1347e07a7bf5cb7b8df5af4081070ec9010a897ea9af08a8cad891cb622d408d261ff0c0b29d44b2507da94bdc316e158f342279c918e6d686b0497bffd09b3a242644b51f0f908eec3d6e986baaf7b7eb4c1f3d9e4f602566cf49f0014b30dc241a457e821a3e30fb58f1e466bf2d6a4adb407f57d8fdb1e041babd7}
\pessHexLine{576a4359daa7f5282b6daf7655344dc6515e0507a9a8f6df40d4a7e41ed3a8d3e0b560d03fa121d40acbca4df9651b9a918c6cc0345141bf010a02030ab3a730d18364e860c691b0833cf3190ee0aca0ce213d47dcb6217b240ed19d6ef8a18781282cc673c80867545e9627241e4a86adeffce69c2bd8d8694cf35dd60d763d7b50c43bf4251f6fc3cb6693460b3a3928a0d5e69ee1c05da35d8a425e8442b0}
\pessHexLine{9db8d3a15dab0d9630a69de15025bc8ca30987ecc76e9b5205ede1f774164288164a47d4b6c5fce924eeddfd3f86ad80bab0e3d553c96556e33eadf6a68d364e80c58228b4cd830f131ff4d9945414e860cc6f1be55e376d0f900bba8eec5ec91816dadc402b91533a3ed2a5de3905c9133f0e6d0610bd79ae332627858324ee392a25a168c4dd57b8c4ca0b4c48cd808a18ce1206173eadf4989e13fea036ca}
\pessHexLine{a9ae74afca309519c65e35784aad06bac828fe2b825fa9c458662ebf07bac4a188635694e6420d1166bb916c3765a00b4bd6f7970974326dee273d826e4a139fad95b9327a6844d9a4631cdc5c650af27ec889e58acc1682ba7796d690d71d4848a119c3dbdd936bfd8e9668e34f291e15419350bc606c764f207ae25576b93ca5ce121c317c50617376886e0b9d8e546951674857d662365c96ae9d54ea064b}
\pessHexLine{57a78bbb5770537ab6c376f279bf44012dfd4c855c8adeddeee22d062286ece7c20621421fd1a35dcefe5f3782b3d121e8248014f4a4cf9c207d048c79d1cd0d61e0cca784e12719cb060337783617b645d7b6c2ab2b9835d8990a9e2f8303a9e82e6f684670422d9e17ed84d8f6e94142e13ce06afcfb0fa1bf251513b87fcfdfce02d14fe91e4fe9c66434cd33e9111e966b4ef1378acdc4668221a84d4ad2}
\pessHexLine{9b5cf03e61e5f351ce4df3644d68f81666e0230a05ad0dd8d4c89feaf21c123dae52f35efefafbde49f34edf158a696b26b46e686a1c2d487c4cbb5f9167699fb9d658280e004e44ea60b74d1601d64a09179690f5d124ed2d606d52c2f9eb59178d965b71696dce121b451144ed15c9f72b8d1051d7b7ce32d3166df1eed57b7a14c7f3f51f7767558c566f02dd25bdcde68be7956a9b7767192616a7c4b33c}
\pessHexLine{669654aba1e99b619898017d0bd96bcf9f2c9d7b37a6ecc67466d3f3665696157dcba64ea0367b0c4fe648eab4bfa57f446a3d36368ba7915a56fdd6f39f3408fab8fba4bb70c138992dd60b88ead99c34377d9ae23babb4d3d353a8c96c1db2066ca8d19d5ff85db0020b1d5419ffbbfab704ff01504b030414000000080000002100ec762b4fdb070000a416000022000000416e616c797369732f51524143}
\pessHexLine{4d506879736963616c537570706f72742e6c65616eb558cd6ee4c611bef3292a3e9131454b73f041801cc8f22e9c602dc8966cafbc50881eb266d85eb29bd36cce0ed708e0ac8d2039264090a32f39244f907bf2267a92547593331c69246537b246d2b0abbbebe7abeaaa6acaaad6c6c2b11265d7c826f9fc8be393cfce0a7ace44f9c488a63518041fecfd029eb665b9d75861110ccea4c20a958d41aaac6c}
\pessHexLine{73a9e620ca92464b51ca1c84ca4169b52795b45294d0d498d1566d20d3655ba92681bd0f02252a6c6a91219c3d393fef651bac85c13cd0352af8bc15cab6d571559772462a59a9d744bf728b7452a25027d264adb4ebbd6a5e624ff34cbf962ad7af4e445d637e2697da6e513e15e5129b2dd285989644fa045583c7e55c1b698bea42d4e8f99dd193f1ebcf5198ac1834184d5cc8ec25da664cfa0233bd44d3}
\pessHexLine{8d693de263d2570c28a19e070468a6abbab5ac0e348428991e3468535d3b142ab1fa9414b05314246ab2ef7e6e2c20a99f606d0bf890e782dac825bbb4d4e46f721f3958913f9ab6e6b8f858daaf308350c1215cfff8d788be9e4a65bb1a21ece714118f0218e8899e3d59b472092111209cfc5645115cfff40fbf9a66891cf703ab79306b15a470f4119859b935b8fee99f1c797b703c37e8a20dc804a148cb}
\pessHexLine{6fd9f625692d3add5ab085b0147e0645de41268c91e42d0e475b20d9dc3481281b0d395a3415456e03e880171c56b6cd11884b23e99b3778a62e4069a80d56808b14ab29e6a99ea5cc0fbe7b0e9704c60559fc3b783160f2fc6af37c7945a0008448cb9ec3f51ffe02971184050f9fb6cab92ef9f5da10a4b996a6ceddf97a4ea3e57a7419794e82616047fcf17b58c5b064deab088ea0e5af101734e7945b12}
\pessHexLine{cd3db4e41bb79729ce00cf1169cbe1114c3b9acc4a5ac9879d9e4bb49043d811a34b762b9c50b895b84a9436d5f98295ea22d8bb45bec1ba63850b416629b5e106fb70fda7bf13ff6e2d1ba055335de690bbc1b44b33d190770a67e50f6c259948bafbc5fffe17e8a91514571450abd88708332bdc348079052f1c4af146a3944e70d9119f02e3a69da60d96b3ab811d6f182d1da2c0194151af6d8a2bd9d826}
\pessHexLine{a96a28a278dbeef4351aed78f2c355af03ae44666f2094d2c955388774c0c56a4ba78d8dfc3374b1c3e488f0b90317d692c28ace71d2b455ca1273d2cac8a917ea453219bd52a4aee18048ac11aa19fbc7472f8341c191345d55b1afe8d4e1ca3a94eff7c1031e7800ff2bcfc12140098cb60d5649ced129fd927d10ce0e8f720a68ce05d267038a2319b994c2cb2bacd256c9a50f342fd6217a0594074a7444}
\pessHexLine{27a578cd52882f5502c9d6b2dc90b8f53b0798795ff17acdecb142e29dd98efd7a43c2c6c5cc3a580a235d39f86ee17334a5a353fc8656c0e26a331b9638b360e4bcb0b4ec1949f2f93ccc4bc80d5840ca9615283043a60f0b66b8706796b3f886d78b534dc5bfb6a437d7c0e33c374841152e0e8f16118c04f5bcc91a5f5dc84a5faddfe33defb163ff2706b7b64fa56daedf7cef3838cb9212d5dc16efbb6d}
\pessHexLine{fd20bab52dd3351586f5c6c9fe2f4332fbfd83e8f6d299a1d66458f91b4d397de84b9ef99273a7b2b09602bd9a1ed720c87146d9961a94a1f09fb85608c215014d5dc78cd0fecfdf6098fd5a9b97be3962809c837a869c4c07057df10dbf6515879defaa22140b5f69c270951cc4ab64921c44ee6be26b751487e17efc949b3a3c9e622985fa52c9190566c23458d082fd7846c51623fa49a8170c025dd1ccdb}
\pessHexLine{c70c55f975f9dd815aba69027c89db5154c35d68ef806313fbc5225a276102940ed18a8e67817d6d7cc6938f08b5cf519c69ef449c126f187634d7f9b96e3ce77c4f255cabb939367338333a4f6674b6c367c9069f505cbff9fde1d16379b5af73ccf58de37a87766fc715c2f376ea1a48ae44053a398da42ca715958f17ceb4ea259bf564e1132bd71c9f22dda4db572407c90184db840945c200d1b80fe5d9}
\pessHexLine{09095ac79973eda960d4dc4de25cb726c374e8fefa48dbbdea9e18f01ee7283b1a9a844dc3f44e41dab3212fb83bd30517bfd17528e9af5d9442a89d7b899d6748dab98167cca357b4e09412c926b3ec2091e4e8ce76d195f17730e191bb8e5bfd46ba13d851d67808e27109be232ec628dfeb762aa5abe0fe8633bdbb0de89b94dd4ab815f9faa0b861c3b79a758b8b7ccb4ea577d2ba49e583a7fb91476cdd}
\pessHexLine{44bbcb3d43ed8e367fe2fe61e2fe5b4d5a909fbef94ce71445fed41fc45b27cb258228fe55ca9738cff7e748a09b46cf5d2ad6a77cc825548038173a0353eefffae820e3bad801921c9086c379ca0aa1e608e1c8f090ea94cc5b7447826f337703116fe6269bc124f2cf8e34e17cdeb9ecd58dee2c5e13067178da7e9e5c6d6df14159ac2f45742082717be6dbbfbb1ba32b7fad3ed5506b8a352cfd9b8464dd}
\pessHexLine{7af03d9b6fc274e59606a116794ed9cfb51c201b2f9f50a425810b66f7fa47cfdc1eff86a86d68c3d42d21af1468f8f68ec6f00b2051666de9f2540c540ffabbb8a5b660ebceedc2e463a41578ce6f8f8c283799386c10f3866fe082df459cbbd1cde889a88ff00d4dc1972da271333b8285bb5c6e7829d078660ba471b2dfd6e26da2d4ab49e28b51c40efddaed1a725f16897e86ea51f72ffabc81bb368e0d}
\pessHexLine{d8dd27f5f7bb9b6f48feef04ec1366df85f9443f2b3759745b7527f376badc76dcae5cc9aca82fb1c27409f3486b3af0689698c76f47ee417da88578c0eaf8968b1f09cd71397bb0671864bacfd0ef0d8dc14da143c08774dc75857311453b177be576ad2645830055ce7fbbde04ff17504b030414000000080000002100eafc5a8b70040000260b000021000000416e616c797369732f515241434d50687973}
\pessHexLine{6963616c5461626c65732e6c65616ea556cd6ee33610beeb29a60b1490ec4489d3f6e2dd2ce064bbe8215bb849b07b5b8396688b588a94492a898b1eb6c11ed2630f3df6d617e88bf421fc249d21add8f21f0a3481217166383fdfcc474a9495360e068ac9b91536fde97a70f96e58e07bc6e40d777515894326b7ace2517472fc155c4a66bd082ac32b6698135a01533958a70d9b726099d1d6822b38b87b0d}
\pessHexLine{0eb75ad01328989ce06a2cb98d700be92d2b39f999880760614ba60b6eb8726078a6efb899a7707c122934b415cb380cbfbfb969e77651e753ee225d710541e113e339bc154a383e187329981a6a3957ba1498f907a1727d7fc9aa8ae74371a75d4b72eb536c892e2913ac2d0479c395e50339d546b8a2f4d028ad325d56b52f0f2ccf0895c87237d29507a8640f3f7066dc983367a1f7cd29fd6d185cf3ec0d}
\pessHexLine{af5c01df912eca7903d75b9621b6102be8c3e2cb1f09f4cf71d1ed259dd852ef967ad5b108076f56dd03ba2442acb5e1e532c2a84274d0fb85ae558ec8b5e262b4f13c0290dcc17b5add3123c8603426f3a566481a1fd23b5b4a6fbd94423752fe805ec1ef1ce9c9d710bff7850c3bb75dfc2551d47887580206872b619d2f3b929ae64e691786ee855a3c7e7e01e7afd132955c4d5dd135cb976de37cf1f86b}
\pessHexLine{dbf8a477bad3ec31989975b355520e53a29e437cc3796e81926cb96cef4c7624870527c4a663b8a5892f9841da0895c93ac7c1f3181e79ee64ba12813cc811a245d6f4c6d3c3e4f62822ea792e097e878c2b98035b57c4650b9c6505949cd99ae850198174cb0dbbf79c5acd17f6081bb378fa1d041687acc1e9426831cd230813f6419b4f58292e24ce36381049da832eac94a6ad3c4bc200675ccac3fecf3a}
\pessHexLine{63a63e5d87723006f5693b50dbca90d5e376c466a87dd411a2d45f26404dc221faedafa6e22068263bcc242686f5a4b62e71eb081f30a9158cf01fc7e147e65296e7a4c107c4b40eef289a38324b764ba34daef9d98778d6b039a6e6e0fbd367608ba727d9ed9a23f66a860a5b322951357b75f691102351819de596a630c8b0a8b3ce2cc12a00e282c0eb433371a87b2684573ea2d2ac94723590d00f1ed6f1}
\pessHexLine{e92fbefc9978d4e2d6814061bdae13cffcf3631cf77afeede4dbd3e419d682e144da92d6fe60bee1b43d9cd7291ee70aa8725f64637db53a45b07dd2876ac16ac4b47090a6588f175bf133f7edc2e76ec324758629e455993451ae5b51cc7614dfbcff10a4b1db1163b03af9a89225d221d46c5f49e339e8924f59024d9f1b77172d77e680bb55eefbbdd170f7db5cf06d5ed272e35e4161b83e9ecbe8eed1af}
\pessHexLine{a6ad9901005464fe05900e14850e82d19e83e6ff855c86813d5416bba97cb571dc2072d75b674b53c039a54eb5e1815b5628c60f04bc3a7d0332661d7527fee7effe39b12149cbca78b07f791d26043754b52d4664babc226b7f9db7aee7c3fc8ad6300d88c6cf778c375abf683af116b0c175bd0d68bd8661594b02881e7a32c2ef1bc5a761b4e275ecf69b0dfcfc55da0a27ee849b27c973770eecbad8da95}
\pessHexLine{6c4aa2cd46d46aa2e5c6374bfd7285f34b30424da388e3b70afef67f42fe0b504b030414000000080000002100f94ce37f25080000271700001f000000416e616c797369732f515241434d506879736963616c546170652e6c65616ea5585b6fe4b6157e9f5f711aa08864395a5fd22030e2b433ebdd7590ddc2b1ddb5016332e08c3823c212a52529dbb3ee024151149bd7027d2cf252a0eddff22fe9212951}
\pessHexLine{d468c6ebb6becc50bc9ccbc7733e1e8ae56521140c39c99692c9f887d3e1f3372729b667247b43c43515a32a59503560eb66be29922a23e294ce8a1b2a962ff80dcd8a92ae9ffce28ece2ac50a5e4b1c3cfbe257f07ba2d80d0541f835a44caa42302a615e08502905ca151314724a642568028a4c338a9f258de11cc7e74c48354804b9054173c2b8844c8bbb4d19ced3fd8c2f8c248926f2641b084fa01474}
\pessHexLine{46133d521214502f1d902c2b6644a19a0ad5667a191380cb14e315d1864b48c98dd6ca994c6912c317cf069ce454966446e1e4c5d95917c0da514484c3f1722a58e2308023ca251db1ba31cc16e8b94af3d7e84ab7e71cbd85b5001ab9178c27c5ed7352963439613785eaf49c6bc024bc448b151d4e69c6083f29b2252f7246322bf614b177a2add0e71991c683012ff8acc8cbca228f289a4992aa49511a3f}
\pessHexLine{7272774c8950534a9484dddfece89f9509181f47b45429e8d1c1e0860866c4dd0f61040770be2ce907b8422315b660386edba3f16090d0b9d9a8d38a4340707e0be2308460dae919618fcc0a34e5001efefcb7100e0e0700249e222810cc51c41d1c7e8babe2dc0004c189289238bf86bb308c055518096004848301464081c1d1689f14954224e0ea88ce58a23d78f1ce58eb3f8fc6ff8b91682340d0784960}
\pessHexLine{5adb10d72a0f413ba08383345dad33e8891e99ba11cf25f41fa64b142f6ee1aa96bfed2c31b0d46e8d7192c4c48582674bb86ae75850ea59de5a0ba05bdd436bce14dcaf40f101ee57a0c09e3b58c2b585e24317180b4baa85bc64d84bd0e16b042f9d363d53bd366c9ed6200841701759a1d1323cd052f1e3efa1d658435356329dcc083209464a59a2f7ebd2cd86d00429003f82e912ca4232242fa696e1ea}
\pessHexLine{330ac2001605bcc716bd2333b55e641d6f013d38ec07e47bdc3d7434408a8cb57513cc454e1780ea2690d18998673639341f6e488e6e9441c09bf6c35ffeea4d0d0cc90c816bcbff083b3aaada8d26aac8115a64601d66019a753586fb0f662a8f76f5e416f7a0b186d80d4099b6d106483d63533a6d7483afa44b5f539b2e7aac932edc6d376e6365680cfb6e91618d1fef29ee163a6237abeb7b63681c9ba9}
\pessHexLine{b29acd70294b71be3144a7566dcb76ad776c06cc6971ac15af30c863303512593a06a2e0d87458b38efb186e48b2bb5e4239f0fae964e1b409b4c6ac20e05b9843369dd626d063881ad936ab8af9a42466b4490f66dab394f005453d3badf4879fff3181878fff841d6c5d9b566fdc2cd694f5e96d916981918bc11ab6ae60943866f03c0cd12710581d8c3de47d4eb3c0208a2cb5f927294d9e175279e985c8}
\pessHexLine{3c5620c58acdaea986d7091819f87d019d43fb0f9c615194fbccad4645a50f351eed87ee90ecdbe1ace3e86cdb6e9ba12391fee21a322799476d33ec46e3a4747585661c639c29d96ab97a0b9b4ee77013411955f0563f35b5c164aaa7d623dfeb910ba3605067d585a7c29c845c67af86c2c8d4239362fe6b781bed374b5ef5961c7efb38c60bac063d90eb62023cf1fb5bc145b4b715ece23fb676c36837fa}
\pessHexLine{fa2bd70e7fdc0b23fcfb1adb7b3b5bb6777fa7b1e8dcb3c8ed47c7fce04bac98b6be379b10bc8accfa8bb0597fe2ad77fbd2597f1e05e7d179e84ea1875ffee5097f6be49e4427e1b6d76b8d7cc49fa87efaaa76e8cb875ffedd66c291aec6835b1d03af99de77578551032c26ba490d5bf99b02f50c97c5a5281682e4802b71759c51be50e9b3dd9dd09e8009bb996058489acdf1f89b845ef469ad263357b5}
\pessHexLine{b6a11ca0386c3bb9481f9ad9646e3b6595c792bda7d8bdb7c5bb8ce87cbad5c5849736f6c184316febac55aa6b89ae3d0d8cc10671f91477e3386c05985c9033bc7e54388e45745f0007edadcc9b2547e8e4775cd105156fea9bd44b8c96383135797f3da2f0387be98b95f44e5447e13b9189d7b31cef5267b58df16d5f45b48b3acc545fcf19de2366e929265d7ca10b0b23b9c8e982f859ef0445fb7a17a3}
\pessHexLine{7d6b4677a2ce752fcaf41547c6f406ef93753e7b52f459f2e85cc72ad6d78acf8b2c7954fc1369c5885be00d73211ac347e66c7e1af1aff8d04663df5837f634d95dc31c75b84a1477352f0504c7f16eacf0ee2e6dd0e655a68316bf30e68257fe107693249908b648752115e2cfb6d1721cef3921a3ed351af6f077a38e8b353a323a6f54186272d7cd2003e1f3c340dff733e08532b77bf88c3ffce9a7cfcc}
\pessHexLine{f5306b90157523b404a7df53985af9e0b02dbbdde5d45145167a0fa2431ba8020f12ef44d51d1863f8855cda925aa3a92919b17877cad18fb6d43528ae655455cf6dddb1fc223ec936eb3b6b1b3b8736f1aadba703d0447bea03e915c79bd0a997499253b8bfecbf3ab8c4db03ed14c397b83a81e473ecf4af19970dc703fcae0dffda804b3c6012a0581f6e18fb1c684d3abac63caba612cb454403a7615ee5}
\pessHexLine{a015eaea51d039e31877c6de8939b69a784d69ddfaed44bbd5e794ee36ba83c5e4e4502c6c059321ba18aecd65473f3658b518976b2e20ffcd4ed55ea4a5b3d8ed03a549ffa8ef1e99dd38853e6d0a1d38ff6f45a0d3bda9ced6c1dd7fd1d5d865e0f7de7b68dbb7d79b83108ed724a8a93cdeb94a43bfa7c4f6c79f803c7cfc984591d826dfbc33c5069e8a38f4ee9bbd1f6d5cfb654627b9ed3dcccf8096dc}
\pessHexLine{edca3a05ed36e4eebe714667aaa85fd9c6b2241cb439467333fbb5ab40b4e19911b89ea3f1c6a5bb75616480c6ef0d645ec32c731775a71d2da2afa561e94f29716cded1618f24ff12bc89331c3ddb59dde846304e9173299e78f8bff90dee7f00504b030414000000080000002100d8a959bb590500006b0c000022000000416e616c797369732f515241434d506879736963616c5469636b6574732e6c6561}
\pessHexLine{6ead56cd6edb4610bef329a6b99444153a0e50a028ea007612a3059cd4b18d3a48a0102b7268ad42ee52bb4b896e5220358220c7b6408f45aeed6be9493abb4b52a2acf4540b96c8d9f9ffe66779594965e050b0e25a731d3f3b3b7cf8e4744acf292bce595915a802be8be98c89d78f1b4c6bc3a50882bdbb5fc0c514812d50b12bcca044a66b85250a035c83a1b3822d41e6c0046053153ce50604337c81a0}
\pessHexLine{485990cba2904b129d5c03371ae45280a8cb092a2745bef09cdcb2f640c95a649a54652005c923cb646d62b8bb170856a2ae588a70faf8fcbc8d4861c5146681ac50c0b39a09539787038d2dd1737ad223141a8f78fb70585c49c5cdb43ca13086940b56a1577dc94526970f59556176ca17d20c28176c52a0862732ab0ba68e28ea744ada0221452acbaa36f61c34a62ea71a4d222be749c99aef9129334146}
\pessHexLine{89d9fffa9efddb6238c3f41156660adfd8b3a0527cc10c255d1292c08536640d21536c79c4cd4f984228e05b58bdff33a29f632ecc758510b6678288070174f458e68fe7355f40480408efbf125104ab4f7f7b6e3a25f2a87d31d2bee4b580040e1e80ca8bc1cbead33f6be7a82a24d508e1a7795663828d8137cfc99f0b32fa0bbcecdc7a3e8690c1840e6cf2c31f7dd0cfa3885c0408a736908fefa019018b}
\pessHexLine{97c8afa606422d4b84268203986cd36cc4cc1e5090546da484e029ae6d8126384f649e78014d27e4bbf5aaa1c7946942af8125614eaf6fc1abb38161c3520353c7f61684adc98307ceb9297504d4d650e75aa2eb727db4703e6c1fa9651f7c4cb416e6313043ba168e45535b26966feac98ee8fd60599628a72fb5a01710d6b1a16ad3b088f575594641b0608abb6a7b33f75540d97e8a2f5049988fe1cde56d}
\pessHexLine{0c2ec741d0e145f1256dcf414811c0b9b17086979499e3825dc11c2e29cb0e989269b24bd9de2742d9955cd8d0d30bea0498131a1e463f0cfcd4b1389724b64f490d69206498f20ca36807bc5eecccbb73e98fad68d3a36b53052fb7d48ffcfba11f5823558b8d00ed404ada5906e149e77597a213578fae6de004561ffe18d465d8c6d59567eec51ddfeafd5f5bc1f7d53b1b59a5b35d21e6308b17ace83335}
\pessHexLine{a1a1e22cbae9f6d427805cd6b19db12711b05d5ac2d5c7df6146b63e5ac7697ac41426c57732b20622d8a358062993829ae2656b6cb4cbd66d625bc8b5e0b954e5683a5a7df8ad3357d685adf071d017b82b6ee25dd8beb3cfdea39c326c99b8b8da28d5b000654700d766084758c4058a2b33fd4ab50fd178434c97ac284870feddfd573b58a3c0cf48218d9ffb77c4eae6dd1ddbd63bb86f3167ab9b5f87cc}
\pessHexLine{7bfbf776b2dd7836b5c9b6f6d290876776ad61768e48cbcd463bd03914a5d7a3b62e6f195b7401cc24756fdb1a3f08da304eab75d97edd4048d0c519a5bfc0446391431c47bb892e89641e0c1c05418639904a54b4d8c8ad012a544255bb6fdd6937c752a6321a1192be15253de87752a728a9a4bea50c3a8c7b73ca99a0ed136e9871b249140bfcd26d987e5275bad1ceb9b50ed872f2feab1ee1be076c8d76}
\pessHexLine{12a394a031c992bcd79b73c2a73671432e9cad17aa27581c6c67d1f01b68bd050bb937eed7108d22a73011d441ace03fd3c5c5cb298b3066c70ae7358af4dab18d2a9af798f9263c966a4979b6e126f4e9501be59ede5d84bcc39b1cd6bcdf1e0a5349930f33ef99e38c638fb9e1e96b346ef4ccdaf9b7094cb4b5a1fb49e86f13db033e6cd37764af7b7614fa7cf951b7df1f7b176ce1fa4ea60aec983656c3}
\pessHexLine{1a94dec984846dcdfba9f9df43731846b80e746097a074bac077d6292adbabff4b536ddd4536ae4444235bd403cd1aa3c17eda6c8dcf7adeee22ba8acdec64d8b5353f834764d747b325bf790548fc87204091d9ff5d57ef7f01504b030414000000080000002100d673e96a0d0400007209000023000000416e616c797369732f515241434d506879736963616c576f7264426974732e6c65616ead565f6fdb}
\pessHexLine{36107fd7a7b8bd5976aa2e498b76013cc0c9126c401bb87180020b5281a64e16518a64492a4a3aec6d18b0b7bdec1bec93e593ec284a71eca44d1f66209675bcbfbfdfdd31a236da7a9829266f9c70d9bbb3d9d1db7945bf399347da62923c7ff61dbcd7f6a3338c23e8127c8560f10aad134b89b058cc80ebda088936835f9469bcdb012625295a4470dc32cfab6429bc0383160ae492914c68054c15bd3fcf}
\pessHexLine{84427a6176851e3a65661178150424d724ae428467cf13c56a8ce9cc8f178bcda40f9b8234136d50413cb068c853118a286656f8aa462ff8dcea956535bc6b98f24d3d932b38114a789c2d510aa6e65ade285d0b26a3aff74215ba3d62c660311757da6f48ce1941e16081ccf2eaf81a79d39537675470d43b17fc237a179d9d36355ac117ac3684da193add584ef69de319a79f6e486cd11d1d09cb1be113a5}
\pessHexLine{55c0baf1211e38e4214ce2d0e7da74116b76fd3325e197c808c1bdfdefc3674be10cf94f687c05afc35972c5ace8dcfdd60283251cc0ed1ffffc0e17a7f82b5a0ded65921458424bf01d065a46865406f83a931446baf1d13085836902c0c62d4c607f3cea5ba30093664cacb2c0becb9cf88c744e564942b452a3d55d803c109f73edfcd361280aacb332c119dcfef52fecee8d47147eb23b3159f0944ef6c6}
\pessHexLine{9ddd1496376454b12b842abc0eb9e55d3a86ce1a556a59dc792589ae71c51e49f2ffc8ef05e143cff4c3ded864cea3715fce35d6922f75a30a3ac06bc609a32dccba2069e62d5394e0f226669faed397ba459a85be8276c875cd752ceb8cb57d65d950e153f58dc8264cd8290df615667d20028678e7bac0a1fcce0aee81f0f2e50fdf8682a3c84f4589f611e67d1843ef30f624406ffd269809b58af6795431}
\pessHexLine{302a1b0502a63f8248430b1b236fee410c39e43db61bcc502e59ddc85c621e1f2511b3a636a5cc49dfb67071fbe7df8332734ef31d57e916ee75c1eefef41e1c543c84342f8179a81ef6a2a7b9953d956a9b4a75f980a15258e7cf835100812a3b982ae2b47373862569706d04ad2195a63d69aa8392575abbf03210b20d4decbe0d7c42bd9b013ba54b3a72a2a64655e4e1e22ef6ce1be17c2651ad7c95ebf2}
\pessHexLine{44edc4a03b84aac5525eaecb666a45c258f622366bbf4fb3055d00cca6a1891feded255d33243fd45a7e7b03132a5896820b547e16621f368276c4823a26f88b48c5efbeb947c3a512b48f696317a1d95a51d0ce35e9d614bc783005231a840f7b937d7a903c0dd3f03587dbac6ccc78bec9ca8a6bb5b277fbe3d1cafa7918ea5b035f37d7778be35388fb10600996c481cbc79784e92fe3138aaeeddbe61aa2}
\pessHexLine{2bb223d6088af46e45b6e3576145be5a0fd2e4355d2a0f37e3fd95fca4fbbe33bbc1fbaa7abf38a6b0bbdbcd21b5e0308611bb2a829ae3a76ed38641a5458bb49de9efcbff98fc07504b03041400000008000000210016a3b5ef3a090000151e000028000000416e616c797369732f515241434d5072657061726564416d706c696669636174696f6e2e6c65616edd59dd6edbc815bee7539ca237a42b29b136}
\pessHexLine{490b235e402bc4cac2ce365def4580c025c6d450a44b910c7f64b9eb02c1a258a4776d81ed5def0af4117adf47f193f43b33c33f8992925c1445030492c833dff93ff3cd385ca64956d0eb179797a3df94222ecae565210af94a1659e859e1f6eb176b4fe6f98bb5f4ca224c62cb7a34fc99f5739a2cd328f4434ff043ba0d8b80b05866bef40a4a33998a4ccec9175e9164b9657d1748129d2599f423c8e624}
\pessHexLine{ae93b2a00202395b4258528a28baab5146c4ab212f33197bd2d2626996acc2b9cc298921cbcbc3382c4211911f890589784e5e124561ceca9622cf653ea209e58c89f556f352ae645c307e18038e9114827a3cb2868f2c2b164b99a7c2932632df4ea6af5e1beb2c2b49654cb9878f397d152e7e8d2808e5b57a61c2d88d577f6ca92723569cc45eb24ccb425c47081142a6b2b01259a89e7cff864ee8bbbb54}
\pessHexLine{fe81de9e8571816ff4e6cab2d22c5c719ce04f92c925c7eb068be5dc8d936c49f65264bfc3ca37f4f0e35fe9ab24891cb25778a094d31b874e2cc2bf87f77f332b49adb05792534a2b076fe894be95221ae5ef50340a51ce5f21d45a74058c53babe034e20569202fe69c094116efe6e1314b25e20e2853ca0f8b73486f22d8d240a0a8091ddd2db871fff4cc1a03190b5d94a2d421acb05b94e4f9854d6b575}
\pessHexLine{f310958682eb8f55493dd1badf138ed2a1e1fe70ddd3c39ffec18e1b57a16368fcad025939d6cde680b69f5d712845e429bbdc0ab937a4cab23dc13e3955208456cd4de2ca6bfd0505e892dbd2e1d6a6f2bf0d73799db655e3f3ef2b232ad7424d8e567918704c9c213a3793119a6725cd5cd08d24b30c66263e277e99e405a6019a245c1777433f29334c2548e7325ba1b34561455240261091cf6bd4d098cb}
\pessHexLine{6a64f09018a8c101302d59dc26e4877e11e495bc9e4e162f58a0df790d853c84f4042b3dee68bf8c08430d7dcb430713a4aaaeca075797991e4b642bf58b24996f1699d6668c6caa4d85cc0eaac7ad4a5248faf923b40867a4f556a9506f2b08c40f00ad92331a87468cd3cf20fd75db6873a0eed993aa0d3eda203daab5ca870fff34a5608fd9a63ffe9d419fd2d1ce053dce9957550d46b2a033fe75d07e23}
\pessHexLine{3c3920acf12be9d96ee96ea859787a40b881d6d31276d363e564d7837a7cd592935a72724072564bce0e484e6bc9e901c9b31ca267db13b995f906c0ddf4bdc6c3386e1c62c8c90ec826c59f843963ccd9366693a84f869c32e47407e4679aa95c3ca1fb095af0ecdea49f7b8b91ecbedda91d145d70a32213714edcdc35ae992ef753e0ce3e0ab7edc56edc2801aafdec8ba663017904ecba1cafef280a63d0}
\pessHexLine{150ce3b7366f21911c2d53edaa333abeaab18250a59d57dacf9e6e211ec61a375833c6b27fd9801c3faecd9ab5f62891a6a08f36d2134964e8e187f764434b9ae42093abb0b87380e54087d5decf504d7a1f43f55f29d2a122a464e2da42c54cdfea5703820a93f0b3c6cca98edf86a1433a36f3b43279bad77b4e5527921355786972cb5ee90fbfd8f6adeef19e043a2ab7e306b2dc0189f1c3991bb77cfa44}
\pessHexLine{e5fbbc77748cc66d527756057f527d99e68aee24715e64256f64f8f5ef7f6da762b29d875eb172c06a3764150f799d25d7e23a8cd8014309cca66fce11653c97997a0e199c04223c097da6dc9e482912b72375189ae1f80239730a622a53e6add3c7806e833052b49496a02225d803a32fc51d9fb3925c5a224ef03663afe7a1423024a4e226ea9ca4f9c75c8221419fc0f317cacc6aa36f51d8dd34e442e5e7}
\pessHexLine{2747a749f341fbe1c35fe806bbf607c2b12397c52853bcfd62b0350aedac8cab49a274dc389cea8b6df69de3a0e5e6a0ad61bcf814130d9b51279b134dcacce2533ac6b2207daccaed39edded019203deea15306e9b9460265e5307c784feb81b6640d25283ba9cc512baa2790bfa943a754301160ffa47afc831abeb6de20c2185f1bea7384e0fe82551e510e26ebc949bc88643b8c88a1214c87094b85aab4}
\pessHexLine{3a9b246d5796e0c61467cf48ae471cdacb77c6f6a343bc0be7d02cd1c2f855c67e12cd5b6b4c339bba5996110e02eac0a2a7b1798e672e8a7b812ef1a31a74ada88727b85b82351c3239e02b08bcb8275f44b9a4d32f710c5053fb5e27e7f44be5353f346d8ef674f9d5553dda1101575be9aacb8aa29c77224ebac2b89ab8546ea05617c41aa638838d60b970cc4c8deee93f8cbd4c8a76bb73bbf2c1a3757e}
\pessHexLine{e0433f0e337191f3dc87a0c5cd616e543a878aaab1cda1c2cf841e28ff07fda361bdaa7aed80bf7a9f7324e84c3105cb301859f36419fe5ece2fcd106f67fb42e175e766fbbd82bfa88bde94790f661ba1b59171e1cfc3950b53136f40bbda8145b093f247e29bfdc8cdc24550803a6e9095be1e6262532eeb06ba510dc43674a6ed9663dd5a5779bb19e81edab5aea7476c1f53c5e54e4547a249e8e6aa731f}
\pessHexLine{c4dec240fe689c63c240c8b5bdd150fab52e8afffed4e4e0f2f810667e68d3fd02436ab9bcc2fecde108aaeb0a101f990d137fc87708bcf5cf652ae3b9b9af345b7524b205b670be9018203d5a84cb4c530b6b5172fd803d28e92229e004b8401a95cdbe5e5d934ea1c33e6fefd43f718063519460215f3317e1b1a0c498e19d3b96d55c0ed618606c790787bbbeade37cb3e0db2f7bb441b029d07e95d70958}
\pessHexLine{534ba91d9c1bc5e755b7da1b26e8c4707f2abadae4f2bce7d2b1c7aa4aa78e444f1b71837c238a11769a82cb7340f5afc4c7d7f6cd225e2b047dbb58f20cb51fb76d7ce25c555793b58cf9bd1d44be2f30845417d39479ad4055544cd3104f430ce71b37eb9d9b2acd023bfb45a5caec1715e8aecba6cfdf34ca3495d9ee0d8103c34cff4985f4195b436fc9b4afc7cef4799af5d8c7e35f21db76553d4eef6d}
\pessHexLine{54e77a4cfd9869cfffe76ed9ece3ceb1e923f6aa6e13f55dcff75f5036089d1a698567fb4e40457cfcf4d9e1886f704783f2921fecd9fa5ae9dddb7a63a775ce8f98f1f11d0636ce97d575c6e8784304aae43b4d0a31d26bb72e9457eac4da3b8cda53c8fe82fdee8d81e3f4bada37a356d862f7cda80e9ddd37acd4f47959f3dc3c486e71e67fd2585ee938256dee39934ef6beb552dfd0bface3710d0aab6a}
\pessHexLine{a6263caede735ddeeeb669f38e70f48c7767fb0e063565e64970515b6024e45e6e5afdf9a2e7f6e1797f959a8b2efefb03f436655dec25b71c0a6d62b5bce8546673c7a7f77188ef62ee3bb958e52fdba2c6a53d7ef414d1198dfba2d8d948402cf87fdf5f30ff03504b030414000000080000002100d1bb0568da060000ca1300002d000000416e616c797369732f515241434d5072657061726564416d706c}
\pessHexLine{696669636174696f6e4572726f722e6c65616e9d585f8fdc44127ff7a7289e626fbc03443c2d594e010509690381f01069b572bc76cfb827b6dbe96ecfee7277522e1721ee0d21ddbd2124c4137cabf9245755ddf6b667bc0c106933eeeeeafafbab3fb66c3aa52d3c6af3fac648b3f8f2ab479f3c79aa45976b513e6aba5a2e65915ba9da483ad2a78f9f3d5b7cd9e7aded9b6736b7e289b05a1651f4eef13b}
\pessHexLine{801b97b296f606d4126c25202f6c9fd7a0c5b21605b13170558996cf3a2f060cb181a2cadb95300b387e376af346982e2f8417176a1545aa430e5e85898ec3a6239d6c85aaf27d53e04f099fb5add04fb52afbc23e63891fcbd5179dc0db4a9b286a555ba8a6ebd1b05a80714644d126d79277fefe1c4ee0eb9b4efc13ce3f95adc527787e11459d961bb20a0d555a34a03642d77997b54a37d9a5eadb12e21e}
\pessHexLine{3678993583e7099c4480ffb6afffe76901cf7105dbfffc42bb1b94ad34f4b475146c30cdc9295cdee0fd2adf08a8906bc0034e61fbd3afc3f574bcf6d36fd9f6ed9bf12a80be82f3c77d51cb52e42d3b6321c93d997895618c74562aeb5d75c117fa76a9ea7294757bcca779d7d537804e31c22e4cdf64856a571af4b2e663749656700d19afc43542059abe46aaa6818cb749a18a44b953f69dd3a816ec49a6}
\pessHexLine{dbf335d3d17f792dbf11ece8c0cd7145cb2637069d730aefa3e377dd8bbb7b1e3d0547e122685e413f28d85f406ea1c2655bcb1681612b38f73aa0b22b8807dec90c308cea7521be720992955a2e2dc4062cec286d06a58d533aaeecb063bd19037ebcb878c21ac8dce3a93892927888f165800f26d88acdb14d7601d7cf02eecf0985532f2f7e7034c0c7d0fef6f5cf100a87fb2189db9a92d900c1e2dac235}
\pessHexLine{3f192c57a05a04e0b9a34b9fcab36e61d559973130dd3a2fcb706908806ecd8f087cfcc133c4efa53ff08a4f6c4a87f426b25a2c7d7e68d9ae4218631994ad8098c141a2b18020829385d53956c6bf11e603c51dd248017ea2874fb016d5e27ac11b6af9796ed35db4231459bc8bccf6cdbfc83f33e5c78c08dee560a032a96a054974d8462e01c7377770f4d10928ff4d94e4c89a99a1c63e27322d579563ec}
\pessHexLine{ddb1932bcc2b492649e5bc420aa4c41b934935d28675178bca5e8275556ec4a7b5e4e040dce4fa25c2f5396cbffd013e56aa4eee28c4e33de02b717fbc41d8ee6e13bc77b6362320977d3b20b24012c389c234d7f0f0c38f5caccfc7eb6995127e1074840df4464abf540f0fd60d36cdc0ac21bb193958723853cdbc2d0144efce020ef0247338032823f66db1a2cb4a893da6c5061c9b0395ef0f87302c6428}
\pessHexLine{02198c310bd79bc415fd809c5c149639d7cb62f38a7be1abed9bd753d866c9ee3a59345d34538786fe919206e9f6dbeff723c9bb13d8a6531af606160ecad35b3adabda039ec18bec6f1ca4d55426bb4275f5aa1e1c5fac5dc40b6d2eacaa09994e98d32367a117f70b4beff7ef202acc4398c8735a7809fd978b2ba67601c169c181eddc6b4f3e35aa6fb366c6b7fb2a9cd067b4d2dfbed7f67c28cc286a8ae}
\pessHexLine{31cab4b47e39343a40ebe2f5c9f6ed8f09da7834d3ec86a0cb9666191a22d770850508b7fe01df089c5a4e87dc450117bc6dfaa28097202b3c63a55c09b4f7067be2dd7a12e8f632492633c7308c4d639b9227e921acd58c02df6e9cc892d8cc4d15e4d3435a60442a3b0e83bb8d8144dd4bb990b7c2758632905c9364076f6e83d9f8ccf5cc2f86c63f979961fc509de477a86e954e6639dadfa125db28c77c}
\pessHexLine{460e2977f7725aa0a83f3aebdd24ebde5cee8061fc1251761c68c11b2318b3808ff3226b7f02771b3c54af590bc7c16aafea1f88fcfe9476e806067b98e579c221a542b774bda932ec7b0e4f7b6dbc4cab3a955550b1d07c9daf1067244294c762235a0bb5bac2dae5268c5a5117f5758aeb52dfca25bd085437975a96912b77d487f8545c63ccb0e5403e794d2cf26ebe56790dfe7abd6253e3659daf60a554}
\pessHexLine{b95bb8ce86c21557f4f8dec3b3a1860db63f669b0ddcb238639c4ccfede4fcbe0ff983232a6d677fa4b4d5c282a0d5e13be338872da4096a6f5cd1e31ab6df7d37bce469ce83d126f0817c42fe615d7d62b0f2eb840d9b25b123c97da7a62f8bb72f63b7d73217f339fe535e4399982ba3fe0e06789d2c702a9f25f29c30e64cb45b73673a1ec1824baad721b8b2a6cee0fb103be2ccd9e9de75b346959c3b10}
\pessHexLine{7bdf36a2c9d8bf3857e0ed1d052e89d9a1be3634bf0308196277f7d81ea39a433aef0d3e81561ca938bf34c888d54e160ff8b874dd53b8be35b01a9166fa866e069f0e5011da640cfab796e094da0b55672d2fd3e9f70663878d22d7a57360da06ef76ae602175347ece98a4daa853a728f9e3f7d8770fef085675367eac884bb921b5e967efb5876d418e1844fff287eab05b9752d465e6dcc314adb877f121}
\pessHexLine{cfcd491489b6a4bfb9af62ff07504b030414000000080000002100822db446e3110000774600002a000000416e616c797369732f515241434d5072657061726564416e676c6541726974686d657469632e6c65616ed53ccb6ee45676fbfa8a3b2b932a36dd55b2176e8f3250abdb7103725b560fa68369b4382cd6ad225b2c92e2432579106030331838bb20c0204036de1848e60bb24ffe445f9273ce7df0f2}
\pessHexLine{5925a963246dc8aa222fcffb7d2f156db2342fd971e2c7b74554b8df9d1f9f7c7396f3cccff9f23c2dfd324a934924569dbd7cf3c67d0d97aef969ea2f79fef2860715ad987cfae4174cdc6245b44ef892f97954861b5e46015ba5392b43ce32099815fe268b79fe49c1ca6dcafc641d73b64df365e1b2279f4e127fc38bcc0fb8c0d8a0693249339eb0737f7b96a7ebdcdfe0c7d7d586e780a7fe68dc7c0b70}
\pessHexLine{4fd32d5c4dd64cde7ee3aff8af73c020a07d57f949596d8e918e9749902e71a9ba18afd9f1abbf97bc21b063cd98c42280bc8d9265ba3df1b38c2fcfa2ebb46427295fada220e249a91132ba751c04bc28269324056c9bac2afd0548a0e0811066c14b2fcdf033dbf8375f733f2f17dc2f0b36fbfc29fe9b4cb23cbaf64bce967cc5727f7b4e7af2e317d13a8265d6823d63777ffeabcdac1bf874e6673c97e4}
\pessHexLine{013610a37be647b94db7a29c3d3b9a3076f7e37fdcb833e7c69d3bf38b85b3b865595a44c07454dedefdf8b7c9e41a144a64fefe4a40ff47f6ee35ff2dcf5376f51e0de0097b95947ccd7396a094fd12b4ee274ba03149375142df418b392f402044300bd2a480b54b06e8c04026fc262a4a147e22c42d2ca3b62497bd2a5955f082ccc90fcaca8f416c31080e80847ebc220392525136f3152c04dc56a6a512}
\pessHexLine{f355c9f2681d9670e91470caeb97f0f5b7dfa44b76d5144eb46297474f11698282b2e6cfeefefc937d8160dc9827eb323c50d708aabcf8e4ca790ad2342f7505cb188f0bdea745436f8285c25de08dcc868718b3802ac17b9a3f8f4a66a107c96733462c5edaadab8267b87ce95e83e888a19ec708be24acf7f98992f1390fa22c4f033f7e033f9c59057baec4fc8ce1355fcad0aabd931cad702b70959c01a3}
\pessHexLine{62998bd65082d3316bf6a9353fb09e8344ffcdc67fee12c4b5e4e084ec33b0ee5bb0a900bedbb523002769ce373d2479c068d5224cc8af877c5864bbe2812330d6ce4d60056c151e2f2026b2775d084e3f978208a70511dc6684ee455a81f7f409f4b9bc339ddb835c684a635eb21bfcb643ca7269854b07557503ab42ff1acd35597320a892d2bafba79fd84ce3642c0869c1b0d26f6cf3497a26dfb277a3e2}
\pessHexLine{2bc274cb6eb47e1af4b3559e6e148fb4c2d39c7aef093e84e6f896592a075c55101cced3b49438044b1efc67359cd466bff26c774e2016b75ee063fc0981f7e7474fe9e27ffda73487f0bdfa2e5081d57aa0c834819f157cbafbe31fbad095afdd808b7b9b7489084039c4eb8ca4333f788e0132ddf0b56f2b0584106449fe3ad8ba10348f17053d52b966d4add5428f7e8d172c495cb45a2159029ff59484c9}
\pessHexLine{7ed90200d85bf455ae6481837702ef243c03c5274dda8828ab0194c2a520ad9f79cb785e90d5e50c9e45d1fb9014306d7c6dd7248418ee9fca676a4290f50123d38b3ce04d98682c78da499f94bde0a9974c346ec88f7221da0324ff84af81cef75f0a042035a45fba4e03c2c167c2122e84d3dffdf0ef439a974bb499bc204598c41cc19a02e590afe289f0baf08593a55bcf5f2ed182053190e7c03c608d83}
\pessHexLine{a6e696a0e1826c573c00440b83a4e2a095718fa1bc8bca6ac931e91a016c30f17e0f5fbf86f4dd9378bf7767473d154c10a62964a76ed2eb4d7936809953ba237dd60660d4686e104799f4460b49700b91d28622acd5ad316402151c024a0aab944609e0f7502d35627ef37195aaee59a8e86c3646cca591d7649dd1bb4c078b46a8bba450a7025d9a40707bd741e834013ba11395dc2b7388dcc43de1172132}
\pessHexLine{ab8a907c49077e148d0731e9fd43f1ac7c10b381c8e95454bda8c107fa14a22db8d6c9bdedb8a397da2d0434d356baea195bddafa58fe72a00d98f636f9d8250eb5aa7c387d3a1159431ec5c9e564c9fdd3b43b51b9449d45e1c83ee1631f479500533511d6167c9a13b809202ab7fb612268d6d0776084506f0a0ce7d714265ac6e0eb206fae7546d5f31ed76755f33a8695a2962d46099cea6cce810e09bd9}
\pessHexLine{08c0d72b374ed77336253bd1c1fc6db484bbd6d5b323b021e99bd3c1db82b2293bec96c2a20f47e66429f9fbad6adc2c1fcb97a8fc0d0fd81699f1dd32adb3934c245b6d652295c03ad9e5b00bb09c2733db5c8809043486bf8828aa2aea521dea2ebf748b6a018bb0c8b2274369b5494b9d525587b555c58c91524fe0794f3ce0f8905e631967742ab320d5227994716d95cd840840231ea164beedc84bf4dd}
\pessHexLine{8b515b72710889ce1e0bdeb25e7f48f0c6a8258bfa1ed3bc6a84687b8f50df28fe17a49d5d60b596a15400fa9a5d6b2dffbfda17040f95d9d67853ddf0b94a56690ccd7d0ff62feb72b63fd1a072bb911f033dbff2886c596dcb72a987e039908a959265eddbb0db4fc0b1f0aaddf40401e7a9fa661499380bb9827a19ca2ee1ced319499fac1dbf830dc1178a276ec241e5542e5b663d2fd414e0637bc50bd9}
\pessHexLine{2ed5552e201f7ed06e282fb8aff2822f4d4225d39f2094f0aa760e6b3748726e2523a229603d68049e9caf229016382edaa3031d98435453958001444c4e744f6754d6468811c4e95871f7977f66b2cc7598f1045c6b989292d59850a7570d63806415c8d2d193370278645ecb1b90a270e017ea0c44a897633d6e05d26e647d8d6416551040958d73cb0668ef63f85f43afbbdc4d4097fe4626b0a27953d18c}
\pessHexLine{6b21e697a144b515beb45021af19f616a2cade7b00d62a5c00f8a56d1b7dae70a904af0c132457ca761ab3db1b4a9938e47539ce813980e8c1e4ce6c91204077bdb7315c682ed9fe70e7e370e7a2e050c26b0b47cca85d91f7eb6e169fb756558286c3be8a1200a68cfae8ef188d9078112d2bfe96a39e0bb86feb11a010ce390ab2534fdc435c0d68af1e076daea051239ab8b3f7cc07eb3c6f5e9d8babaf1a}
\pessHexLine{985f53b04c1e90cec2ad39a7c1c0f4b132a0139eab0ae3b513bed29f55842bb0b2f6a255a1664b8202f4404a83fb27dad6d335c5fb3cdea89b75b95f97cec5c38ae7628a096d777532dea3e9d2eb613d5a4ff9d5e450303854838db6753a284921f73e373a8f300d402b3053247b83430a2995815185bcdb1958343abf362e4cbfcc6b6e3fe1dd57495695859cdc9cf375c10e916ff092a7cecc99eb1111ede7}
\pessHexLine{9cd50f501fa2f6a230341db2bbbffc0be8e9277cfc17ef7c37e78eef461b07ba82f6ecf07db7e5415a30804015009d5f0b7e4da87baeb6a170498b26df66be569af6769c83c91fe2c694801f67a14f33abbaf887f6aa8a40dd87c416993a6624b1a12526ec347b945b882ec138472173544a4d2bea0317bab8b188160a4f8add57f568ba5a15bc543b9e995c0efc55716937295df0f2b1842288ff153a1bf621}
\pessHexLine{68327a29448bb4a669dca519c784b480f6b334939998bcd5eac90416b1e50afe87d8d05c0611c9ed53613fe62ef14994075554bae2e92d551699ad67964d626851a6372e6aa29a37ea18d7148317a479cec10c775329264e54cba878023124830ad24dd27c23b63c342198053ffbf40b3da96a493f23e26d1753b1cb71bbb0e32b37f6e05342af4cd52b96d595ba582a778288b59fea70295a425c20c29eaacd}
\pessHexLine{0d6dee26cd5cab0802527a844f34505831fa9c7097a76ad5989ed04bcb0d68af159c6e4c54cad7465cc64066ed1d3e14df5a0df7787254bab66eabc2b0bbe9d9109218e25139c6bbdd9251a123673d708e33c86a3786aea6422e38b0332a7e26b782c4d458ebde21bb9461c9a90f8eb8ea3772e8c9db7d2741ea7d96f7729b49b221a8f77a35272ad8a517c92311196efc2d6ffd651478244c917f0b232e8409}
\pessHexLine{54ca4d63af43d94e5b37971aa6de8d3ffb5bba11eaffcf18fa50fad969e7c30f3ec2cc4d093dc2ca11cc838c5c29fdff958dcf5bb95ef6e5195bd43589e80fc41a711f6f4f99ccb49349445bfb016f81a19ddb2628d98e582d7c198d22e4c927cbaa311108bc2b3a319c2589611e0d6f649f87d325db4df827540c0ee4edc25ff1063183c585152ee467350eb9795c2eafcf9bf5f23d96ea7bbdbab91180739e}
\pessHexLine{966a107f17936aaddbb21bceef35e1de039295b07015037656a0f74fa3028fdd27231d2850edd2d75a9b108dac48d681327a4840656030601ae1d651530fb08b6f212608b0e29009460a5b8d4af715f18e38f95809ef8adf8f13b0198f7f56f936fb4185e4dbaa1468076380f056ec62ea26023b60ba32e0a46955b2fffed7d6927650c379df079cef59e305ba03605cdc7d3b7dd908733415c028c73ec8de4c}
\pessHexLine{1cc93c56c0c6984202e4c95b399394e739f78c3b4a6e8881160c87d89267c5489f38dad38887c509abec02e75087f001c7f65f3ca00da9a1791395a7ef5d8b1210afbe3fdc79d04a659de37e388848780f0df876d49d23cced5d838cf2d6f0dc8fcc1a1d1e9007b8f9354f4a1600a692a52bf31871f3bcfa066ba034e1c6e1743a3da0ecb0e50d1ec1ddede956db8bb489bb04e1242d4a7047a8d741d65202b3}
\pessHexLine{f9817578d0935ca76c063f9f7ffec5414f1c98ceec0b78902c7b8a763d9d7f61db68dc0732d2b427932dd2267a73adcf9505c37288d8d86b5b0769b2cef5ecacd761851b0ac5fc1acf69a823dc324ee0ac208aa1a44c2912300ec54e2c0e7d2f64f21075a6003f41f5b06d1805215b71be94c7c381fa0856e6f2358651fde9533e8b3d672cdd82edc1c51acedbce68d378245ae995a7b216375412e3eb0dc069}
\pessHexLine{6f3a38a3274fcd36472787ee96cb8e7251a54dc80a6a17c63a8554b28e40b179b1631a64eb71903c6591aef048773fce9df32269bd4b1d8b26fa08b1219b22adf2807bd290e8746f5f99aefc1058a3d46f8bf8333089cbf4dac4e90ad1d1dce11912793a050f31f5160910b63e88173fee975205476203e6c169d55f2c727e6d1013de161134ae02ec383987eca0afe417c799f0a625dd78d90e21a3f63ac68c}
\pessHexLine{fabf1faddd250fe2c22da2efb9d917aa886244f320cd22f9c688193418b4ad295d2dfd7c8d27dfa9effd876fcff1f8d824e7659527056e86b0141a9728019b0beadd19561b3d9e3633f0150134d2108970ab7a3c67d0eb53bcf8b9c38e0005fd73c92522ee272732e4ba6fe8bad56f12da74143d387f67773ffc81457207c7ea370bdbe920cab90f26106144791be55875d4430e99927a89505b922cb2996042}
\pessHexLine{4515bfc05de50d6ae723c538c021190d90f61e719de0b7aff0dd8321ce559cfc395d424a466598bb1ffe84a9f4c1da56c5d848f942b5c26b303a3f06fc4bf62d749831ff06688b5dbec9ca5b7c392ccfc0adc43b85fa6c44fdcc6fe85526f7127cd1b2beabc07f4efd5b201b0aa2244d902aac33167e11152fafaae8da2d6e371bc9689d5a187b2c4458601b27382c326f874594767e391ef7c4bf9f35fa41bf}
\pessHexLine{a851f7fa5844ba3f1aba292da5c5f007e5cfaa2f753412ac421413f2758a8fc75e038b8ccc8824e72b91bf0cc14a542411f3b84df32d4d4917002858973823fdd6c10d5cdf15b8c7252be913e2b5c696884075716192f9f822c87601f669b178c13ed0d77a50972e4a3fa297153d07c87342df0973274cef7efc5bb77e9425bd387457ec2e43474a8a7df608072a2e29234c2922da4ecc73803513bf92132dc8}
\pessHexLine{df79ca3ee8a92405b823f84dd7685024ce130f118b5a9eb1a35d5b98f46219eefd8bce7737cc39058a23a193d6e31fb1a0a4ad06605ab75af4a5a7a992e58e3cce11d3abb6d4d132b2d0c52dfb9d3ef6429b02eab5eedff5942f67e6cae6cb1119bede58a027f5d532c272f63f94d339ba3c7e24674727a5497b644755c37974676580aab361e784ccdee78cf6edc85a92b85f67d64bb33570e2412fb6f679a5}
\pessHexLine{c5364263fb88c43d2189d8d8dab4d85124dff73d1d594c1b9b73ad23b4ad3788cc497587096fa147e26d7c93e68e5f2721382328654bd33febd042158eb9efc13752f4dec21a7e054a9f3feb5a72988820a66a51eaa4d4b4aef0375ca7f17a3807e55912c415fde5065c0dd72ee96f484ca83ba375418a19231e6fca16d11e63bcf172d998dd0dcced0efb277ad3595d44de77acd71eea616013d7d43e6a038e}
\pessHexLine{5c71b2c7d84987c881424f6039d1ebc9ddc49c0f42bc313a9e61597c222fd42157fd710e01504e084f442c8d309646fa6dd6c0cff4cb159b2ac6b3b7e2179e83fd0ca44ab4908c6c41826dbcbd7454978e1e55cea7b6f9fa427d425f00c4c05ee811a70624be3f33cad0d36e490edc1e1e4862a6a4ca9ab20343043274247194d0044179b99f3974dc7eac0fae5f1556a84000c3444d7bf7fd95d9a8d17e6b7a}
\pessHexLine{4bcc1aeffe8adb5fee9eedda9309ee13e249c09e3fe2f23f504b030414000000080000002100326449acfc0a00003e21000027000000416e616c797369732f515241434d5072657061726564416e676c65526561646f75742e6c65616ed55a5b6f1c4b117e9f5f513c31e3ac37b14380047ca438b165c99bc4b1633b3a9133ea9de9dd6965667ab6e7b27622a410a1a373de00097842e281bfc003e20ddef911}
\pessHexLine{fe255475f7dc76d737e0489028da9d9eaeeaeaba7e551b91645215f03465f1452ef2e1ebc3a7cf5e1c289e31c5c34359b042c8d411d7ed7a9a64b19888406fdd514aaaebf7bfc48d153fe42c9465e138f7d77f00233129a088384c442a0a0e2c9dc67c3d9069a1641cf31062c9429015577a97e20513292ecfa5fa90672c208ad00922a6a61c4491030b8a92c590e923b560c0493210692e42aeb9249ce525ca}
\pessHexLine{03ac7b8121acdf77529670c3f760e7e8a82fbee3c88ca79007f811c2b698beca381e21556e5ebc2e595a94494f2bf5e241471ebbf47af74dfd758f852c612aac9f8f50fbfc052f94080ceb0386479d8a3494f3431e903a2eba6b7b2cae780ee6e119cb50be0351c9029ef334e7db22759c54a6814cb2b260e39843ce036d5e27e7852f332d56c2cef73853c59833d4e3c6a307f4c7712aa684a6f934832770f9}
\pessHexLine{abdffd02debde45f73256176069f4e71f1cd45c6717557a4057e83d333b2ed3a1cc952a12227684839478d8d2f8c0d6599863c5cd7a636f6451bea57396a1f658b513ab498e2289db64ac82748464a0977159f953c0d2ec08d39fa8e12d3a8401946222f483a0fdc0c0ad836b2e25385dfb43ec145354d6006fff8039c7a5ebb7c2a8a683766537c758acb5b0e40cc0be0718c0f40a70c639e4e8be89e3ecc3e}
\pessHexLine{d85dcf688f312c8bb5e98b12ddcc9d3dd99a7990815bdc7391d3bd8778e236b4225bf26322b7567f59261c2d3e428d70352c311e189a198fb07b8f682fda3c294d7082ab35046ec7139ea18dd157874124658e62609c84cfc5942223d3a77b0b6b5a18cff3e80c8cc51109e81e0fc957e008379333a5a1564fe5390e5a492a9e2c59c34f589effe7264129000cab257b77781b7695075b6673459a195f207599}
\pessHexLine{a2bb854be2e11b358777c746a74322f233d29eaa783868efa8af81ee9b2951917cf5753541ad1f3f1493097c7abbecf96fcf507770822fec49f0b67fddb7f6a6fa9eee3fffa255f247dc13d1b76f3f4375f9e573b3fdedc0eae2d8acaf236bfae2c1e5777f06a45eb3d7d76b5de535a6444a246b1e4f48690bc48bbaa355ab2f7baf615e26a82e19faf4348095cbe04e88d3a44ce123dec0dc14b6be0272c998}
\pessHexLine{9f0f53a992a319a9e3a3e70db4b0c888429cf8a0c32583c5057073e2e9da650c09d2a57942d57a67ad9cf43e29631f4969154d1a5f74d9c59c5ee11b41a505e6e0e3f71ccb15c81477be3b10b86dec6bba416369fd48fcf839161688f09278bf73ba5605eef9608ea6d4b9ee0d662f5b7a964a581dc9228720a6a82ca4ce7686a7b2a51658e1e81ca8d31f0feb3c0981e4132c2782a705ca6a28d342a855d550}
\pessHexLine{67cb2b63d414c22b83b41ba2fadd43f4144a1811ad3ff8f9b675db880ac14cbbd1e67bf7aafce811e118f5f1a49b4291a8b7c9708c25eeda390f789e1f283911311f72fd04ae59ddc552223029a2850b81393610051680448665ccd43ebfa8f36d7b35cff87923b3c013b66f92f9de8677737aa2549c69576754a6b0b20722d7e9f84a553474dae4b62e2287d464fc4e4dfbc06da2c3cbe80763a79977eb54ae}
\pessHexLine{cf825e51d8d582e6c3b1de4775a8d2bb2e3fffbe32a5f636d916f348477c0f89b53a1ffe64cdddb8bff984f2d8fb62ade559d18e3ab798a8cbba1cfe57cbac8e3774016bfbcb6f7e8b31f18518aca8b375b47644baa59d60db786656436e3ee10a55cf2d556b4e12ea84ce6f738a11de8aea9a9cbbf59561588be407b1c8ee20ce8da260de1e168aa579ed6208e828a9fbe8c69ed78294a6f875c2675bcad862}
\pessHexLine{2bf85e310cf2da215df5ddd2be29e94d17d1e07ac42a0e7b18f5ddcabb2839a1c56b4af1cefbcd6e2d6ebcde728fc61ab92df45658e114e68ec2cf034640b80d380a37fcc0b48ba956e7504c9098c1887797eb0f295db731bc285a1da13bbda0fcf2d9c665346e79ed6901e59ccaa4f99814c4cb35f69569caa7e07bfacc4d4d4665d7f0f4f59e7c866005eb2f520fa0ffe20c4b1bec692a53f2f61ab58fe8dc}
\pessHexLine{15e08a405489c9fffda6d7ee8e8ea996ac00a925e2c066fda8877e4aaf630c8c137e5ec047738149dc303ee9313eb999f1c98d8c0d0071f399461eb355caa4f8c9642eb029c672e679c32473eea658dc8ead6f8aadef02eceb29677df5dd8cebfaf6c8e878109d0c2ebff975c232444ae3c16aac5c232edc080bb019aa1628ed8d0c2c7a8addf7b9a9d728a9149852e4c420248a075b3813f601bb570236a1c8}
\pessHexLine{030a135381725a64a9235342e2b2ccb14f2ca2761a3029b17604badd452c34894d534b6828ec01217dde732508d0153e1200d50ad86fd1cebe0638fbf435171fb136e34b831570635df8ddcd35f7476b4d96c43e1bf6757e21d8b0e6f6328e2e469b8f2c0ad9b8bf81bd74e330c6e9826e524066fe98001f1e1ced377bce5112d71ca219b996bd2d9ae8405adf3e2221bc1722392d7e43be41e41b2df9fe1544}
\pessHexLine{ed819b0b140b07a2256c8ad00edd2d000d0b252581c743cee2613e5345ef025a82e6958e0d1e4f7c8c79f47ecc61afd450a40a256ff991bd9ec00ab56b863f468b2c2925162953428307ccad81b69e6fefa36dd8a7bade8086e5148bef54ddcca9fb70279e5bb0f1f8c1c64f3bdb371f75528c093bcacd2c0c077924e7d0ee44be5b6ef7e4cb5ffeedef7fa52388888c168a6a20d28a2c777666191af5a6a4dc}
\pessHexLine{8e062fbffb135857ed64274b32113c0e7d6a9b6aa1443aed28c5b784b557982cf0a29eb7e53470c3e02d7324bb621834682741bdf19c837e30e84f8a523d4f8431591b858d58ced7795e88c4400b3be64bb05b5a9c229949e488cdafee866e1e57d8cea2aab1414536c4fd4d5e417e74c22b335f73bf7e214344f2771e3169d4721d4077173b119db46a6fb370df28eb485b408ba5cc1c769b30d48cea443fc4}
\pessHexLine{ecf5dcd5931ebffd6b41214495d76381be96131bed02873c8b59505b7da1f3357d6c4e3021e694901e3fbebf4909b319d4f20a8de8e465a09bc279c453de8e846bb06a2b416eda2bf40643d6b2a534bcaa436ebcc13704d7f844a766d44d71a77cfcf7fb63dc73d42f48d730fcbf6aa69702c7f04e98fa80eb265674f3a501b86d6d8c0318a4feeff6e1501738f4067d074c838a4d79b8638c6f9bf257659195}
\pessHexLine{c51d3b727b00ac6eb16ee8c93d985053421d91084b6ec4217d788ba1d92092c78fcd4d74b4d05d2ebffd0da801888926041d2269d3deb769afe3e1d4daa32df6bde19c9b74924b4caecac33482ed570b5b6e9fb1569a0549edeb825e9bec645718adb49ab6abe37ad5aafcb6f9d00e2cecf6ba235b1ab6303ce0d6edf1cdf3143a6bb480e9a0455665d342dac44bbfff9434c2deb045f39a09f5ca243c8834e2}
\pessHexLine{36ec6dfbba748269526f75c8a282960fa1b2deeb39f58ca761bed04ff69b153b73d2bd46d56909d31aacc1bb6e7fe4d62778edf1667adaeb79176e8abd4e4fbbab87541d693bdd16353d46d672ec2b5e5133d47955ffba97654a9e13c4e03be73c28f52f87768884282b2fb077e1679d2e7d95b3da49ec42cb4f70dacee08b9f01c6e094792b86009a3741306647d7da2c03ea1111e99d597015355ae35d9ff4}
\pessHexLine{6db2f3436a875678ca82771abf42e7bd32358dfa63ac4ee1af0508f5d465a907332d18d64e5de19add23b2b0c1d6a3babb5abbdae2eb2beddd345cb6a8a06eb0d5d02a9a580fd3338edaa7965a710b69c2b6c3be4bd1b822b338df4365185124b575b1d39e2f85b3d5d49df29e738b59f2d99208c6923aa91bd8d9b89d05584bd87364ea55f7855fb15810606e6de05f53e3cc414fcd392b4f50b6a0e99f3a6d}
\pessHexLine{ce3111d40a3f88f8005d7010b133c7e16948ff56fd57807f01504b0304140000000800000021000970bb73f20a0000ce27000022000000416e616c797369732f515241434d507265706172656441726d576f72642e6c65616ecd5add6edbc815bed7539c5e184b5ab46c29d96eea580b789d0d1a40dd649da0051a78b523726432a148991c5a767fee8aa2ed6581a2970b1405da3e41efdb37f193f49c3333fc}
\pessHexLine{112959d9a4c11a4824ce9c39ffe79b3323468b659a29384d447c9b47f9e0ebf3d3b39fbdc8e452643278259632782945e687bddee1c18fe02ba1a26b0941741de5519a1c882438c8e4424449203388925c6585af702687799a810a252c85ff5606b0342c7b39b303110499ccf34f7250280488c18d077134571e8ecc620959baf20005809f669964ae9089e4ed000e0e7b8958c81c594b78f1e5cb974dad7bbd}
\pessHexLine{742913f805f24c5767628936bc88ae53d51879453272e08953df4755ccaa340b4eb348850ba922ff45965e6662015f172251c5e234beecf59234f1d3c5b2d05ae65ab31edaa5a6e992b55c889b9fa2956a2685ca61f8e911fd91030fe0157a4494ec21ca210f496798ddb2b7d42ab5ae41ba453e806fd3f91c797f4bb4bf92594a8eed11692ce78a68d847d58059eca745a2ca2064d165c8c4ecbc40ced9eba7}
\pessHexLine{d9c21ae8ac0063170512b4380c488211f5c5128ee1ee777f71f1c3d2ae6008c3111c8f7b00835cc92538031f43aec0f922523f97fe209d63a28065e9ba70f29b1a6d953047305c9ba3cc4225da13dd02b4b2eb02f262a632e12b18c1c39dd8b0b1ee4ea4e811b75be74fe1c71b0d6dcf99453f81cf362eaacd05692261daeb2db3e85a2849314d91702d8a53792de21d42e914f8ed6994601cef7eff67d016c2}
\pessHexLine{0a638cb200f348c13586179cb524d9c8d81db0e4a25c2e78798171dc83ee9c8003e88c25b3b8860730065a7ed8bd1ceefef00fa47a8454a24da3f542126646ec864748e988b6363af26d16e4ad0683e176067b5d0cd007b35b6491478b25bc6e3ad3339fec39eff9527f6250067992fa171a2d4e15c86b99dd02ce458185525be229567118314e70912390042b04135821861102240a33a9276fa81412a18a0c}
\pessHexLine{6364a1fbb0ca336456c42a6768d890589ae396cc62fc36f9c54e73c2081f79f864f40de69613e638a0d7db911447342b3bf28c1721573be0e3000ae047cd98ccb5cbe0ee8f7fd742f66c5ebd670e3bf32281298c3f6f071aa5b8cd0caf4b3ea8e5af8309ec0e544a2b0dd5612d7171fa51352d0ed7f3d5a184ad081cb1a7b3ecd06425130c3b08f6ea591770daa5494c0fe98c7201eebefb6778e485432f1c79}
\pessHexLine{e183bbeffe45d45d20b239d2f73b285bc1eb9a940b1c0a05760d498a91736e4a140ae9abc98ee316d0de18fbc6377aa701da227525e1e86091065379354de7d3584178530a41ec27664e97721bc1e8a07b5b310a7444b974b2911ace3a2c305c3847df4d9f1a7b003f14c9a5dcc4dd24c1bbcbd00b8d8c6c25e0b5a1e3f169810ef63862c6e230d58f9a6b18e9279325617ed1d37cd6d860383846e422efbd05}
\pessHexLine{9419bdae2ca25a077714be95a59da4d40e9fe9274af1d0f7b0a79ae6329e2310977d1b3e63b387009c140b9961f7464814483f0db091240036c08c4f586adc91454a12e82ea21b898db208a21bdbff22a0228fe4d283157683581bd4efe228b7b8a089b621b29f228708515d6ec5656c32dfe200f5d52c80b9b7605a2feb3b34dbc765fb48da6726fbb4d2ed6bf6fb9a5b0d8b3f18a69b2ded7e554e6c893821}
\pessHexLine{d9730c754238b1fb31ce6a4be9e384e0bdb63198cd6afc8e76ffff3796e6be6162d7de31389a761fa86d14e4818eed417bc2200ae98fae56bb98df5b7317ad6bb944a32e85eec8c4864809a2e9b482e86c30da84d8ae60312f525e67c3d6bd90e26c57a19266cd89d9eabae8d11cbb802ae7b8b14f8fadf506602dbcb68d73eb2b4a78238168cb7451c453da840825a674f4f25adb9231b9dc9b624ed80d9d8b}
\pessHexLine{568945a0d2178f41f76dc434965392a80f71533c07187e4f3a766fdda9ddd7a861d563e962ad62716239c6ece1aa6100cc9b2770f7a7bff52aff7ce07cdf90e8a56d68e971a3731a1baa9d22d75cd3193bdc32386ce450cc5f8e1e8dad47cfe3ecc287328ce18436fb8eaec0d59ddc98ebb3d2d384d4cb43026054d6908f37d41da54191ccd33860eac7902ee4a5f0cc56bdd1065b516d4ba882da6664d92633}
\pessHexLine{7437d950efa398734f3991195510b215f7799bf5e77679dca17be66df4a1c6972e0fa26d1d9990bdbd4f893d56a28ec09d5adc6b3a7220b11a14b08d7f32180e148e62152befc960543d4ef8b13690adccc8a81c798bad7faf772db2882fb17e7da57b82df56370c6236cbe435b53867d4f4af0874271122a7eedd83f25a685cbb9f23d200f1dc79b91071fcd20f6550c472b0025c1eb81dbc9f31686ce5ee3c}
\pessHexLine{3c3a3adaef64b86fb4a387f6dd4828e2f9a9aee1e7d46c4d11950ad925ecaa3c92e0a90ecc1ae60a57b66f70d6d9997910ee80e00ecf71ec61fcdeafa9b52f381266549b6bc67974ed8e605d88378f1204dce069947c795560468ae532be254b2eaabe34d197b2b526d374a519ccb37401121b4cfcbeccd2747e805a7c92631a2de3c88f5475a1baa1cd2406da5c878b44ef414dffc51064a04a1fe6bc99c117}
\pessHexLine{691a9bae6655cebd31174fcaf67d04f273e025a841523a5fcb41be5720e35c96e3ac044abc320ce61109a62ea5da456b4e3ce35bd07251bf3555c9317844ace46226832a13a4116b6863ad161dffe71052ff5b6a3f881274942fe8deb03cad86172e2689610fda1c248cb713eaedb69e6f2d1d70ed1b8f75753907a99fe64db4de90575def07711031a2021a37c3a6a9d834e25592062d4ae4c464415c5da594}
\pessHexLine{cd7fb3f4185bac8bf00bc681f99c3cfe1cb2798cceea7d8488ed14af469bfc3d42b7e3d1c269b8727318b5d247652e35a0c7e5670b50eef73e9ebc61fceab8cfd22a197cdb78ab65c94615e1fac1a5221935b092f7de199acc77929bf68e2d600ef781359e481a3eebbaefd1670fdabcb13fa70f1de08673c1219abcf07d22327d250b89f2890141cd90cec4a5525abce542a2f4142d6a34b3cc19657ba52e7e}
\pessHexLine{ba584069c70575f2e1acde2e77dbdb6f08a4b349d3fe8a0d776f742e280b121ffef3efc6dd0c42ff602e3007a983515921bd48c9298f7841f595ea0929584902727de0d08530d90e5425dd7927dd1a6a6917533a7179b5b6f2aa7070376f38b9bb89d06e257e15fb28a0ebcc5d6b9f0145b8a677283787a3bed3ca4ca35c5727514df184db7726fd7377ff4da35ae8aff60bc44edd85d76db737f1ceab8b3eb4}
\pessHexLine{b8153aed69739a87754539b126b6744cd960552cd3dcf6e055c1e0204c1b25c2bf6035bdd24c553bb84d8076230e549c69e669c44736a775de9ec0b9abfb662a5eb47530e295ba13df722bb7028e06b5c3eb0a56105c0ee898d9aeb02acc321d4c244981a15683b7223424c2f62f52b774e9c58eafb4358695fb00b9b09add48ee969b9c80228f924b9deb96506ef05229c640b38d86709bf0d5040b82038688}
\pessHexLine{a0fcf683c1855a17fa118121eb008649073058edba90a136f7038786d2c754c9e71f041b1a2cdb823e063ae81b1622e958cab2ce61f27eb832a9e18ab5ad02966ae4fb208bb5b90511d6a45d21a5a437ad109baf2a2fe8e29bac434719ab26769467fcda1b2ccf0bb52c545e3b65ea23263ef7ed7ffd958b0ad0bb0efcd6c308fefb57feb6d23f2dd2afeea8c7197734dc08bfa146d879e0bd21bd374d3fa269}
\pessHexLine{dd186f22191e6916b591218de03a7e0b471fdd5f694b767873e3f557f297f40ed0ea426bde7c5b49bf9d3530f701bb5fd896a4d6972b54cf5e0834549cca6b99a8fc1d35d53e6adabaf5fa18659ca5b91af822e366d464c770b48fb11cf61f7ef680bfb8df8cdcfea3fd55f36010d2e316c7681ba69c69efe9242b312f017ea7fb717ad327c7f3cd70c8bfaacc63fba379aef78ff29e2f348524af7847a6df0b}
\pessHexLine{31323209e85fd79b6fff03504b030414000000080000002100e0714f790d0600008913000021000000416e616c797369732f515241434d50726570617265644275646765742e6c65616ecd58cd72db3610bef329b6d343a9d8a62d4f0e69a63e68dc64d299a475ecb43d645c0e4440221c12a009d08a6e3d743ae9ad974e4fbdf54dfa267992ee0210455252ec344da7398424b0bf1f16bb9f2ccb4ad716268a}
\pessHexLine{154b234df2fc7c72faecac1615ab05ff52649a8bda44d24b3d91c6ea5a66ac48be978aebc529ab2ac15fb069215aa167cce6859c26adc98b4a6492158f1b9559a99549cef4223917ac88a2c3834fa24f61e5ee60c632b40f85d6af9aeac0583617306df85c5860166c2ea064aa31592d2b0b35e3b23151f422970632dd286b9cc8bc6135171cb80f1e9c19037ae676d143c30a984925ad0023589de560b25cf0}
\pessHexLine{a610fb915459d170a9e64e18e312cca22d4b19a2b4e00698e230d5368799ae17e8ca2d4875833809c8649d35d29a04c312808814a214ca324adc0966da588a4530f4cb38af85319855fd0a23450cd00742813e93e8e0308a142b85a95826e0ecd1c545ff70a2485742c1f38629db947ed5fb094b13f42e67785a6ef1c2a5fae8b5c81afaf6ca9ba7d85b3a9337da461117b355a8df609ab9601ce2858187f014}
\pessHexLine{0b02defef4db08628e9feecd3de0e1490424941442cd11ac3d188fe01ec4f1fda3a3237cb92859515c04dc9305a039ee041eecda1cf940dc51acc328c40c4b41ce73db0ba71b0489acc370b2fda85008c586193acb3de543181f8d506728e9ddc73dcb4e1643ae6a7983c749e5a46b514285ca82a7c1443ac5badd9d457cbd0235cee9f508be80eb910f372f68efcd8fc0f0ff372eda7d7c2701dcac7b9bcef2}
\pessHexLine{6a37a87ffb1d8a74b37bfbcb9f3d70104427fa582abbac449251adc7f8753ba27ffdee3401263e4d2cab4e865b30dd821de581210543fd53ef18bb07c7f0c356fd8727305da27a81dd83d3d7860c6ee6ec4640ce0750d0a6c3c3e97dcd6cc2e54d5a88941ede2fe2d7aa3f45f53e4a21ef9d35d4cbedae85e75375216107ce9c76eac24c69ad5f523b3d0356525e04e593f774be65630533fd6bd44c177c6833}
\pessHexLine{6cd6d855873113b4655310b4fe81ce538869b9d20b5aa647289be9927abae4628427366ad13fdf89bed7e301ed1dd79677710d9938c34f36416d0d3a106b279b696afd381ba1313437c6d12d48041cea05bcec869d56b5e6fbbd4c529c5297516bacbd4cdbb44d53926896338543d343fc5f753eded6667b28e69f5c89bd50297739cd20fa2fc6de397f4217c5a9262fdd82788dbcc1552b2d6359e283ee7d7e}
\pessHexLine{1ece82aa9719a333925f4b6fd6766e88f51c00d183c05002d17114068904e0ec839aeacd20989ed364059325f290a954ac5ea2834a2ba4159e65e057213389b462959a6731d8751d4ff1e465c64a5948e1f98b7381e4c64acfc800c9c66a424d59c1548633ca859506fef53f1d51718ee1a254afb649ac5ffa58ebf155083418a7cf2bf456053a858c07622a849e83d510a421221034ac91dd97aa959c909c9b}
\pessHexLine{94a41346e2870d431f751cb32ea93bc5f281ab51e24be72b656cdd388e9d84acda2b7557bdc06303c7ec52ba3f56ed82c23826a6764c3c8e32dc1b8fe81679324d384e068aebfbfa60fc7947d7c113640825b2423f0c12738d1d35de35f4d791001d593080d3291e8fdb5837ad2394f73b030b9b4caddda14e6e6309b4990f37db5e478d65d8ee26ae086f612ddc1354d84e0a3be26168e3c8e9f10e92ff0c3d}
\pessHexLine{c703d71ba8ef44b2835607c7d00a7d1f4b4bcdd38ce17d77fe5ae73898c9754c97800f0b05e2f1e171270eb8c3c90ce7af6365e16785530b9c2cdf1edd8aa585966b4431eb9fa53bc9f56cc716d00d70d02f762080cdc619e1067fda8156c5125e622e7e48548dc99d9cef03d4aaa52b93015b7baf3be05a52bee3224257b25f04aecec34f61dfc94d6ab5c56619bbee8402e4d89b1f6127247a55698303e146}
\pessHexLine{da2552acab8f1ff2fbd665b8bc3047d235af5b0efb919b4a9cefbdb3c0fb1c98d800d5221502b1d77d68bff40c5ff7d7c150ad42fc9ad46f4362343c9fcbe06e4db7fa27d0c69f6f9e4e17d09336e90f4bdb27fef6e75f87e9f5c3de071221528fcda40b85b84e6b87566b823e53c5ec2942b7df89b22fb0f2a1745da6aa29e9621f752ff6710bd52ac0dc5cbee3274987b2e959aab45262eec95bbcf68a02ee}
\pessHexLine{89122b2e866bbd4046ae456e9c5b1409eced5bfe9af337504b0304140000000800000021004d69777b950500009b14000027000000416e616c797369732f515241434d50726570617265644361707475726553657475702e6c65616eed58cd6edb4610bef329a637524a98584d8ac2800ab88283168d53374e61a04140acc891b810b9bbde5d59928bde7a481fa0e75c7a689fa0f73e8a9fa4b3cb1f51fe91e5}
\pessHexLine{a4405b20060cf1677ebffd666697bc54525b3810ac58196ee2ef5e1e8c8e8e352aa6313b627a86fab994b3b90af84d922329528d160f972cb52768492e78f4f01318c9b9b098012fcbb965e3028169cd56609c084ca4069b23a8da0f94329b174c43ce8a0994de6b1cbcca1bad54966860a26509dc1a20577356c0987c64a42c7586ce8857d672616278f828108c74144b118e0f4f4e36f31a3165e71aeb78a5}
\pessHexLine{42011befe1989f4b7b90a6680c9c7291c905a928ccfc7378e5123a25b7c75a4e352b3b161a3cbce04b8a250828e5442acba5a0cc965f21d3768c8cd2d87bfad8fd0581202559aa1a2883a9130e8273a6b97f122e0cecc3736e2c5cfefc6b046146b7d5d5055d511a968ba90112cba220c870020ba9679510ec0f3743fbb682abc620f62b72eac40938332f217438bad0bd3db888dc8a3e04b71ab8b49a415a69}
\pessHexLine{8262844e9a333da5c54196e640e61917849ff23895cccc80890c4c21ad5f145a74a9b1f4e1257efd28c845e5dcf9bafce5b700e82ffcb447d11428a636efef3d8e7a61f884a0ea9d94ac284ed21c892e182faa8c7bde1be503ad0ed90a6f948dfade3ec0a0b7c5627fe0501baf48b6400b89bb73a81c96caae8e352f311158874c32448d627537c875c2b7c2ec13f7b9249a89a9777011efc5e7c4f5dbf22181}
\pessHexLine{41b4cebb6363473c48e3af3f810bab257098c112726ebd1974255d85e9d97c44ab99d4e6aa90d70a11f9d9b0d4b570bd305cedc475a67291187ee1934da298f8250c8428e6256ae6ea2021ba411c775858f50758700ac47591a6fe1b5e52a32ab04461bd7e0c2fa48b0a7589196716036a0a33129fa16b474c136fad46523320105d43b112c6735e64bed95ce9605573712596ca0ce1c7335880a82aed2778fd}
\pessHexLine{027f404affec0d841a0a3eb1ae1f01e5e48af11917202257b07c4a45f20dae3a3d241e3973ded6b0a65ddad06e24b5ae9a02b582fde182eafe6c7f781635cb70c555ad3ebb56f96b3be43bf6f1d7f6c8d0eb378e249bee5eb9dab6dbbd4590c6692e39f5cadab1baabe578cfdbcb80b08a5366ecf3439879f9d8f5c1ced3b47d4a814411496934f3c251f7f2ddef2a9673fb20ac855ceba6c2ab0c45cdadf2b7}
\pessHexLine{0f54ad78f9ee8fa0ed4fee4d8267efb5bc3e812eb85be11bb6f535da55e55ebde97f4fa49bd690dee7ec9c4625cdf85dc8e696b20df09feebe1f4ed8aa4fa6524cf5819e4238990ba0415adcd12a668ee430fca20a8058ef743cf15503977fe269eeaf5aa6ef6f6d41149d43b6da49b8214e1d99d70cdf3235a36693e22645dbc6bebe83a04dabc71afd2fb9305dec43c2183819bfdf58f3d3e27b83046bb513}
\pessHexLine{ad40b69a37db4e3f1daa4da59b22cd6eb2337a68a76982051605fd7a99c616ed2bb533ddd9086d8c856764f4c8e3f6713eec321fd6a707efb5a9cbb0e2de7f6d30b4abfbc11362cd938fa3e2df181537f06e6354dcc8c08f33e2da8c50f9caf09415a7b79f3a3b502b621ed3abfacc7905e37ee734b82ebbc641d23d38fa9cdce25be7edd6b9d48a8d9dd83d868857dc48ad3da45a3a907ede39a20e7ad5be22}
\pessHexLine{764799fed35e388e0b391df4f7a2fea77b516fdc5f8b76053fbbef49f33dd3d809245f26b92fa42b8694ae23a8a9ee7e95960ab55d45b192a62db29c295cef152c358d255dbb164797b9bb5e5ebe7ddb5d701aedee699d0441bb4ec80f3a626d7b1ac4844f26dd9aa368ebed01a1b28ce252414e3f037a5db495ef87b6d9886a7f9374a4bff6efe1bd7afebc636b326e7ca91d789f2c6e243e6550c157c5db46}
\pessHexLine{ef2c7658df52612e26928ea85d7eb69f22c217ccc62ccbe8b89ed00f8595d6476b6a6f2495e6be7b39163fdd8dc5832d2c7e527f5409af7fb5b1bd31e9f66c7f100d1312d25c4c8380ba8efbbfebc3dcdf504b030414000000080000002100e6cede379f080000e018000025000000416e616c797369732f515241434d5072657061726564436c65616e496e7075742e6c65616ead19cb6e23c7f1ceafa89c32}
\pessHexLine{63736989402ef2d2002dafe124da8dbc54bc8017f2a039d3e4b435ec267b7ac44710200872883f20c8d1390448f205b9277fa22f495575cf704891b4147ba55db21ff57ef7aad9dc5807432d8a75a9cade976f8797afafad9c0b2bb35f19a5dd504f0bd95187ee8d64ea8c1d99caa6b2d3f9e8c5cfe08d70ea5e422e8ac98b92f741cce6857255264b301a5c2e212da4d0a0f4bc72909aa29a693c9af0d1b744}
\pessHexLine{b1330ff4215536ad94ebc18b8f3a5acc64391788f1fad568b4cb68a763e652c39795d0ae9a0d8b69f395884f548a6c99e6dc43ed6c5d124b979e5a034b821fda7ba55393293df544df299d99e5a598cf65f68528ee51cef6d6b5ba376e67e7468c8bbd4b97e65e5a3195f099d4a544fe8d552e9fdd88b984911436cd5fad645a31c77efd5622b85c7916aef19ef5f86e547a275dd9def200b520ad83b73225ba}
\pessHexLine{ebf6de57a2509970a4526d50ce191a89f885126d8de43b9d52bac4cc999599587d81c8dd580a2479fe8b33fad341f3a97b440185494581762e9dd069b02d2bfa53e5be9229441a2ee0e14f7f89f1e3733c5ba3b45138d3b839e840bddf3393578b4add43841b10f5bfd1710c0fdfffd3dfc653dcee868533b498541a12187c027652ec2c1ebeff57a7732fac62b17eb7f03cfc1edebf915f4b6b6071bb3d8d0a}
\pessHexLine{397160d5347778ed4a958ef9dd8a883e6bac9c8166bfbf16e95da2f4b7a42a8c0294aad2acb5de2f9bcde851e4f4d0a9efa0456941b2c3788de2a3f4c8d20ad6904b5c16d2c1920e5b481acfe8bddb4182d77341b18800b07cf8ee6f671e2b547a628a0cf11c41d2dafeb55cf7962a73f9c76066722a1a9c33c449c47a85d453977fc834c3e2e1bbbf2f7f425264a005bc84fe378c35c214d32b5c52aa8d4c4a}
\pessHexLine{594c505d3d67852e1332189dcecd12bf27f4e17511212b994c552663440bbcfe11acc571c39cfc39f1f4ced86cc8112b9d4a43aae8c9d958662d7748f087adc8a0257243b0a9d1533bb45388c84937e4a4d1a6770ed1d905b97a3f8e7b53e9aecaf167701613c11a4121c6b2388261d3ebf7ce7bf7a2d8819889f2ee24c9f386a433a8c81a38cd85c6dc14ed8a796dcdd48a596f6c0cc5341da2365748f7bcc5}
\pessHexLine{320cbcc69f02bbde87158ed5d462a18977642f50ebb39c9e63183cbab2debf82bfacba5358fb410127b0ee5dc15f526fe318debcf0f0e73f80c0cf4f51d0eed3b42076b447d02117d4d940f0f75494584404bcfcf81354d26c0eef7f1079177c74948999245a261b4a77f9f216f1d925bc679ebbfcef6d4bf55e1eef6dd10665f9fab5c93847a19ba15eb7a1c9cba4703e1c3172b7e9823c8f81ebd47f2c79c4}
\pessHexLine{1eaf576a8d9905def45479e59e11ea48960295956374b186f74d8140d0844dd9252433932572414a2910411035896fdbaef26c2c2c7240123c43ae448a05d89aac275778a7f9c6ce12915e5983db94b1f0f45129b5037a0a9eb65c30e6985aaf17f00a41ab5093000955681a5f9640345e01a672d47661f11630cfb195a312ed1bb23bb9ee088d2e487ee8fbb22e888993b6c683aabf4327544e6197b0e1068a}
\pessHexLine{5bb34c4ec2952b23326e8326978cc01bfd71c94336463975377b650fcbeb1fbdc19f59eae8faf5de75cadb731f063bd7611900908b03205e45651b84000e2779dff0be16ceaa151609978fe6884820aafd68af21b077c41696688762c47562e4c874d4dd2827876873e56376e8fb076e111868a781d82ac43bed8e363d7a380210ccb807f2a4f60436e872bb9dcfbeddc9379f697ae6f698172d2e0678a70581}
\pessHexLine{55eb006e2b967b9c36d933d4fbc304f03c6b223ca4c3c7d83d6c8244fc76776bb904db78cc0d09f6b4873ac147fcc7b7ad1e34ca0ac82c609e000d36f4c43ea86fea9928c4683d53e1d0a0b392439db338ba1fda1223f78e47242c0c18c8db44d0c116dc3a1c59e07344a030a2e95cd03003564eb1af9516b11906d1ad190e734248054da0333bdeedb999f7cac1f6d968399bbb354434b60cb3cccab23c60b9}
\pessHexLine{202c66c64816452d2d3b2a390ccf9cf55c7725d6ecf2c790e02470f601a1f9f09c7cf76851f19a7d945f4a5fb5cee9276c4d3059c8ed769f7af089dfe50dcebc2f1758d8ffd1ecf60767ad757fb013c4bfd56a62ec8ce30d3cdc8661a2b3ee441425d62954ba3ee5fd2db9a3a8ec467bdc5c84821c77dbd310f780fd183e0859605e088dae56877d34bc183ccd4ef1ae92b9b5a46286acc3d9d64bbd7feac7f3}
\pessHexLine{3f961ac953e63d8d9650e67eb2f7a229efc35c193bded1fdbb4055e225ace5fc5e607269251ed97a6095a553330c3b76ca3a131d76cc2448ccddd58f7352acea3c8ce0804303a8f7d915ee90add0b6fffd2bd423f5bb3a129f4a0888ccc9ae88c9918b8a800c9d9445ae69feb4c1e2db3716318ab0cfee52577c1ef347dfcfd8713742273ee1ed78a176f2508d8e248f03cc7a26482b415eee350781274ece37}
\pessHexLine{c689a2f598d36b9b3aa2d4c5785119bc684a4d441dce1b8af3130a0f84e069b799d155536cc260f17f48dbd96a1c751e4528b9ca2ac9f4b59f77ba67f149a5b7b5de8dd86c3b568bb17426756b3e51f4b2d1cc512fd1b1498a66a369e7a9e56697f0c3c661d1ba3f68976e4ba0c76d3372d3650db4e9778fb618dd831d0096d6d01053aa487399de612e098daff24f904debeb0b672e7c1e326815a5f9d18a2e}
\pessHexLine{93e53b4bccce7ce89686131b35ca5860ad84a6c0efe421cfee0d214e02f5a4411c955262e1be007edb8b46bcda77082c0921bbe4947bb202334ecbf72811519b9059dcdf0ddd4815479e9d5ae110702b7be26aab232c59bf4d9a6be53dffd8387a4e9e437ce3269d56db81701cd09a3bdcb35264848e75783093b92db1dfd80cfb991399750c5ee7418ed5a034184c559d52abc1d6384fc919e3bd45ad9edd3e}
\pessHexLine{7357049c010d4d80253d8537abfffc7b6f83b7a8f7aca18388496a2cd63e774815b574e829b9bd6da1c22ed6bf1104066938a127539ef24314d25ba8bf1baefa913f70e2e7d5da85b19cebfdb4dad6037a5ec08a6d70b5e5e214a2c3ea45c73c8009f178266bdd35ab0ef6c2f4f7d07f0cfc0f504b030414000000080000002100f2b69f9311060000fd11000028000000416e616c797369732f515241434d50}
\pessHexLine{72657061726564436c65616e5265636f766572792e6c65616eb558cd6edb4610bef329a637329199d8402f06dc427112a4856324969300095c61c51d895b2f77a9e5523f297a2b0af45aa0e831971edae7e89bf8493abb4b4a947f6239700dd80287b3b3f3f3cd37238ba2d4c6425f31b9ac4495be3ee91fbe7c65b06406f9a144a64e8d60b28aa2473b5fc15b2605078395e03542a6655da80af4186c8ef0a3}
\pessHexLine{16ca826256cc9074323d43b34c61e751a4588155c9328457cf0683cd3ba24897a8e075cd94ad8b7e514a31161919d12b6150dd10bd609c15ccf0d5393591f84c659a0b35d9101e0a93d5c2865b9ea2aab02f27da089b17a7ac44782714d7f3435696c84fd94862b5217ac1e48c44af48d504f9a9c8ced16e8806c84c96b737454a932345595b670e2acc9ce75154a11dead24751b0c50b3a6347c8c8d2eed78f}
\pessHexLine{ddcf258513cc9e626973706fa3a83462c62c82d4199320546599a28466ae44274db29f08fb16338815ecc3c52f7f24f4f19c6ab2a430e3e69d22e14104ad3cd5e367d35acc202601c47b3fa824818b4f7f076d7a4be25ef360b57b18d70a8670f00d98b1dc78b8f8f44f14cd18a1c545fdd334f8f0337c38c6f768344ccfd66f6389630b464c724b6a47a2b2c1df984be0062c41ab1494f61114a0c034e1accf}
\pessHexLine{7f38d60a8bd22e217645ec734e98ac209eee1f4c13e8186fec25672b3746670eca3b94808547ed735d1b810698e2742b8e097c0209c755497563569b8a920d0c661efa654e5de20a10b09f46a7648280220572208835281515e08265562efd1d4d4f587295af3a0348cfe68c6e922243df27a4ab0d16a193daa20efdcd87fe3e882b445e513e3c76e3817fba1c6f4201538901e25c922a9717bffde57452896a}
\pessHexLine{62734a73ee52ca0dc9fdb1ce0b57b629c91d12828d194906d6412ffedef9d536ee115beadade9cf34b354c1a738bc679dec637c87d28b79a69ce77eab20ff1fb979a3bd81609fcfba703b5b0d81fa1144cbd5162ac4d919ee084f045159e7a9df89d26da88e782536b192f7aa2b524d8effb0b245a38a21ed92cc21d83857cea8d6dd8d8e258a82e552d772680daf28832d65bc79c2429c1010ebc756880b591}
\pessHexLine{cecfde12ecc7ae6d97ae6dc305cb2b1724b07029182de99e4cb2ca633ebad7e43853e84cc59e80d2aa2e0eb59a18b2df480c8e250cc9216b98aa42f53bba3429206efcf0f3280ca7ed8098e54c4ddc9422fec605393274b9701d5517a950f272d6133880219d3373f8d01c1abab65ff630ad9645111ec2df33a737961d328c51ca96c33cf938d6a87c4f911f9c48c1ea2e51b49c442ae424f104b22c6f18c813}
\pessHexLine{7e14e8e7069e29c402f98e619c288e538d38999ad3c0f33aa45d13827226c71173d3d6d69c92e3e8cfba490fae87e8537cf454d683b19652cfc9c7115de2675ff0a12eaf72d613a496c3814b9c617218fcf15b44c35f2d0bc71d3e7ab8c141674d9b6fc973f7c3718e9468d28f61eaf8a0c53531c579585bb69c32e0ea7c73685d8a693049f8df7bfcc0e1e3e16eb27a3972f29bccdc3f4b057f7c7dc822f55f}
\pessHexLine{1c2fd2ddde22dd4b7713ffb117867fd28be3c7bd6b59d6c988617bf47e4ceb2226c93a9c37ce2c4d0de9f63a4aa6a52d4c1bfaf4686a2c40dcdf3fd82ecd49c37ef1b1c757d8be4e882dc2a695d6adc52dcd254d5e560ecfd723efcb46950bb825d9c659bff40ec8436d06d4de34f10d9b778d4c8988d35dca7b77f78265ba97c0032825538eae185ffa7dbcbdca9dd85b8f9acdfebbf3c069f3ea6d1daf9b37}
\pessHexLine{387c9db96085e09bb41b51773cbd215850de2a6c464ee566ce97cdac3904502eab4d44d2a472305d4d2b57bef32b6de59b4ad8ea96be726a7da7b31570be7c1e9e07672e4d43376fee77a709ab3e1574fbae8deedab27d2ac16d8de874cedb280396da9c5d45d9cd695b81ad31e5bd6f0df9b6f8ae9d5db865f6d7abc0b558bd757fdba8e4a5ed2df6fe85789b39b3e2d6cb30f6cbc66af7f2880e0b47ce68a0}
\pessHexLine{d3d8deef6c6d1dbb9dfdad3ddd32cf1dd7ec2692ff8bafce0355adfa149c97b8b0101efc1673032286decc6701e1d31dbcf1d75cf5896ef1cb19f10a2d997d3309f9ec7cb9719ae770f1ebef10bee10ffce4ef272ee36b70cc42759cbd360037376857151470fc996f6edbb1c13584bc81a31b68d09347b329c3b7eda69a237dd945c5ddef75ff7af90f504b030414000000080000002100f725739168050000}
\pessHexLine{040e000026000000416e616c797369732f515241434d5072657061726564436c65616e547269616c732e6c65616ead57cb6edb4614ddf32b6e77c344666c03dd185001d54de000aee15876033470853179294d331c52c3a12ca528d006d9f4038a2e03145db49f5074d7fe89bea4771ea4a8c6761e8de187e671dfe79e3b1645556a0323c5e5aa1675f2e46c74f8e5a9c68a6bcc0e2572f558558d89a2073b9f}
\pessHexLine{c0093762816044fa1c0d08258ce052bca0dd52017d9b19426a6540963cc30c665ce63b75d9e81413d87910295e605df114e1f4e178bc6d2c8aca0a153c69b8324d3192d3ee635149918bd49b099b5e6a6beb8867bce03a8331729dce1e2e316decb9d77bca2bd44f85cacaeb73e77fdddff2228742a78d30e0f70e79556176c4e502eb2852a54acb8252c1af24428da9531dd5682665e5dc28f8f288d4982be4}
\pessHexLine{a47cefd35dfbf59f0b67987e819599813d8da2a8d262c10d52be522e29a3b5e12a0d493cd794ddfa7361bec21498820358bffa39a63f8f8432ab0a818533459bc308dafda4cc1fce1bb100461bc0f6bf51710cebd7bffbdb744adb83b030a55de48d82090c3f039dcbadc5faf51f51b4e0e4880dfabb11193f270bdfc3b3d687d1253c3b2915169559d1e2b68034f26ce5020a99e615e93ac1af5197c0ea6e6f}
\pessHexLine{6443b1ce12d4128593329f4c0d74e793aaac9d4f04c71d3827b8917eb2262cfc3a6072953928563cb320a4df1aeb9a7c988adaa006511498099293abe80af352a3bb9e0b5d1b484b65742925097ab3d6c4d4c337c3bc1709053076d69907d4d8017b148a517b7cd269975076865c26f59cfa6d2be483f5ab97f1fac7bffefe3386460972a818bb9ed984a9b63acf06e883db69836bc15f43a5cbac497d485424}
\pessHexLine{54742d0a6ac138c72bc9295b84485ca05e393097da692d78fd1c6a2942bf920eca4eb1697574919f3a79969695c0bac5254bdda797143f850f94286adbd465809ca8c900f3ee5f045fd8e860382268324f2b1e1867984bdf5b49ebb3bde34d39bd602dad7ff83544115c0b37621842ff94f5cad5da6bdd1ec2d58a344a4ae8855dfd5f2f49573ae36aeaacb6b15fb48e51ab1d0b45d2a137ef8e6142caf4353c}
\pessHexLine{7bbba6a4a0b6a88b465e6eec7bdd6f8a027b9bbd4e66e26e5a9d759313f992f04c50812f3ae121bc915b4aa8d3321356b0517929b39ec4e67eb0e6333e219e95abc1ddf99dbc20a6b05a679cfa80a07d0037d50998ed8f5d1bd27bb49dad7eb043ea0cd72b67aecbca8c12d1a3c1b9873cb16020b0f9e5e69449cc0d68319d19ba764c8c13da23939069305080021d9a6623b62151764e636914da9acd0f86f3}
\pessHexLine{187a3a839af8d293c3c884265e507b66f06d492d0f7ee252796553f8a9cc53d35005ec3c766540ddb1a4a796684320347b169e3e5a62b003d83499e51f9adf54cf0c2bcb2b64ca134a77a3dea20de78dafab7b4a78569b381c0043293bee98d99cced73ffd66a7956b73b6a49d23ebef1cfef90568709636cea7a57eee5f10ef9827b0665c5112896a6a66f7dd7958c42d5b591668b994d0e03c6f6d1ef355d9}
\pessHexLine{98db6dd08cddbd67c3b9bf6789e2565ba1f4b379cb638c2d93bdc132d94ff662f767df0fe478c0d8eee091ed1b1c5da1145c059827760fe674617790d3eb00e3d8a7cb39ec7aeb71c7d51fcbe3d6dd9bcb79937a1f28e98fdba4260b4b1941937bf78d1db8bc8e44f3ebbe9e397499d98fe15ea0c93edff4fd7709dce2f3915dbd133e3ef200b0ba724daf5c02efa99bd0e38aee692e0388e66dfffb5c380450}
\pessHexLine{a48c88be16598327565681dddd1fecc67782a08f82603bb571bc5f7a7b638b9ed9e6ccdd701f8fadc4d604eaa7bd45de870283b93c0d98abde16fafb03a973294c89d62fbfdc0c04cb16eea5c52de57f80436d2cc12bbeedd11bef8a76a675e8e803b28522d821844b6216b7c025d1f06da4181412bf6577fa49f4e1abc737f573336a39b8e9956633440ff92822beb63f37fde3f52f504b0304140000000800}
\pessHexLine{00002100d4502a416e0800007e2100002b000000416e616c797369732f515241434d5072657061726564436f656666696369656e74416e676c652e6c65616ee55acd6ee3c811bef3292a37d2d6706267e6300eb4802ccf66067066bcd6220676e015da644be486eaa69b2dd19e496e8b00b9060872dccb1e9227d8fbee9bf84952d5dda4489b946caf11ec22360cf1a7bbaafaebaaafaa5a4e17b9541a468265}
\pessHexLine{d7455a845f9c8ec67f3c513c678ac763c967b3344ab9d06752c59ef7fcd96fe0bde0a0f88aab22bdc8383095ea64c1751a41896360a6e40274c2a1e0198f348f2161d90c662cd2528196c05994787266c6e48a17914a2f70d42c15a946c952339d4a014ccc335e84f0ecb927d88217398b389cbc9e4cda267a9eccb98053569e2839576c4197ef960baed0a0f565e325ade45896f854ccc1bd9eb019ff52a106}
\pessHexLine{2bed8b25137ab9189109af4524631a5a3dcce6307afb877768e58a03091bd508382d56c8592a62598e599ef3f8245d49ed7942a2b045bed48c902b101e5ca9e7155c4f656e56bd60576f3853fa82335dc0decbdfd28fe7e52a5d314427e633e064108f8d71f049c001dc7cfbcfbf829fdbab003f0ea5cce0e66fff801396aa533e2f4098dbc3659ac578fd792a3c80bfe0a664051f5cc1f033bc05c8b8b6b0c3}
\pessHexLine{c19090322adc9a4296e5093b954b81ba21872b33c38c0e698922061fa71c4b167355cd91b319aeadc23e77c371cf97990e8c055a2def6bc005d74fabbf46153d512abe68213b8da452b8419d08fb648bc319efaef0728d74602cf357f8107176c8df7cfb3d0e646e205e2634e92a3ce51402185f05ac80d17352e7bc729ca5798eae170aa91693cb25fa3bb070c5b225879bbf7f0f2f9ebfc2ddae911b136a2d}
\pessHexLine{efc8c1186ab11a87f426e4381f758d1d0c3004dfb74ee966914b57335940ea0e8cf528fce21a2545ace085798d373ffe60541fdddb6312865193c4dbc6d7f0e33c420692e674e9a66fd8ed8680a36aa9fe511302bb4faa840f45224b68bd5bcf19c2d4525a120fd67432b2e4d4b2d8eccb39308df619d111cb22730128630882a63222c11cfc0e39a33c57f28abcd46e71b06b17844f2ae8ed4f912e72065264}
\pessHexLine{d7f0a1b9dd0313de2e1a066b460cab4f5adbd4bd3e1ad4f2a093efc2dade73581644806e597635d3ce2d70e64c53a1f99cd34aa7e0c7d72c4ea3a909bee905a155ac57098908c2bd2d9ed415fa1b1ca931fcd7e1474d837f861b9198ff632fdadfc2e8052679f8544293d02f9e92d2abeb43b20e45b35e9eb7f21eccf57e52e20c03c1591aeb84681a5f965516a8cb1828c1efcc0481f14eb4a18fcdc92db67a}
\pessHexLine{0521e95ce0dc28e65758dec1cd77ff6e31a2019c30ae420fc30e770a927240c5d77bd462c7e0f65e5c1bd5014c6fbefbcf9398d20caac75bb2c5a534cf8b4794086ebf36ed516865d3deefefe45fefeffe0e3f76f75ffdbc9deb8867a3a70a68179b1b53b39930d84c9bbd8aec26c9059fff0fcc6eb9c053598d4dd033f8b2d9e0d8de66600a7ae4e559c6e67883bccd0710b9b8c6a88d5d6d4ba12d05f72693}
\pessHexLine{1144094b4568c4d986076209426a101c053314895d0eb95f94b1a2485126102baa058f537a5ca0426e9a246a0da275bf6670b0f5be3f41e79be054462cd5e3a107ae39786118ee60e8356acafc6e3b68074f3c2a2babf2bbcb99c7eb6abb0aa04e235d24ddcf541b3bdd8b9d38cd9b82e8e5cb3a88286d770a7a98fff52134adbdc7141cb7ea73b7680795df0f73e050f46a1f5c61db6d9ac84f9715f77c78c7}
\pessHexLine{bfe24ac2e5b9d7e90c6f05d6f84d50333ed3a0d279a2f1d1715a68f7fc23debea19efd327009ef4595f0ac6374186a84e3fe2902cabefddc76fc3934f47c0cf75dee8b79946222f23f867bc3139673e5da65ec44707218255216f89a8e148ed279aa0b2728b8f5ccc80d8ce08e8e8e2df22cd5cb984fe3b4f8b32d1b0882020e1f0683317a43aa6e2e7c542905aba8b9fea09dd25b7ed825c295835e95d79439}
\pessHexLine{1c61d97ac0455d17dfd6b52de4aacad6e1a17a52d7fdf1a909a387877081a7b8ed58a06284539473521ca06697c5da4daadfedc16d870a1a9daccb02be9fce6c48e1fa85b9323dad220b6ec1d7b5457549cb33744193fa1e34bfa36726642674d70dc1bdc99646adba10ee82a6629da447ec94e92eaf71b3dedc61abca5f549bdac16f9d2c60dd841afdcec8eb06bbd9893c8e8b9b2dc99db38c417f5c0d2683}
\pessHexLine{f1605575266fba79d356dafea5b1be0e9235dbf6468819d9cb9856ac95da10b06beb00aa15ed08b54e0cb5f587c47db7a722fda5a2d04c60f9dfb986a9b0263f662996ffdcfc6e842aa90d8bc885a812a710588a99442fee9edb874f95f04c25bea580a0f2fd974465eb66ec0180d950ba2ff535e9e5accbda3e45bf4e4a4a22aa0e6b58cf2ab4568da30d6401e491fe7acc3679f4eb17bbfbc13ab86cb95247}
\pessHexLine{5633ae482e762a5506be0d9723370b5a7b64bb16aa59b05d1155b35c849c3d3046a0931e5c12ab1a2d8b1fbb5b819aa8290f8667c10398a699af7b93406749d49f0820b185e17d138769d4b740d6a6d2df5b341e91721a870c36650cceaaa4311271881d19d2227a67c2ba53c8fba5b6e5f1adf6a6ece1290c0f28edde368f77a814f7ddf3c094e4e6c9b646486218fef42f33b6b4e968b614f00d0c3f3347ff}
\pessHexLine{9b27dbed1de0e43062853e7e8db1fb4d609729cc7760e35b12fa5759259af27cfb82c94cf7659dfdaa2db4daeed7f7dd1d556d018d2b6d0193349ad2eea54cf9ca1cd93dc98aac7bf760d6322b346ac7b2d08839169e28c085f3defe8eff62a7dcddc31ef6d58e8f17c1d7f8a8d5db06c1eefe8e535d13a30b946eed5e459b7e17e216041788489c41a815134430f3488ab9aa7b934d8d7db53d5b11b7edd193}
\pessHexLine{e6f1f28199f149b23f893876a7db0d4833fae219bbb5d2e52e33f6b8d9f4d4b13949e782c734d71d88d3a1ee7d922cc62762718ca13b4768b82ad6a730758f84bcfe271e8572867691dc5f42cbb4ae67e2fa50d0b5c66d100bb954119f4a13d236976fa8092b5732cb6b69b5c7869b9be3ded9833bfb33a8417d8bf182fe3d46c23cf73ccc1af4d7f5cf0bff05504b0304140000000800000021008fc10b1178}
\pessHexLine{0300001e0a00002f000000416e616c797369732f515241434d5072657061726564436f656666696369656e74416e676c65436f73742e6c65616ec556cd6edc3610bef329a637515bafe38d1d20065cc0360cf4e0bace6e8104311c819246120189d452d42a41d05b2f7980bc419f2c4fd221b5bf89bcb18b1611a09534e47c9cf9e6e37065556b63e15c89f243239bf1abe9f9e56fb7066b6130bdd498653291}
\pessHexLine{a8ecb9ca4b6472dfec5b91a6985e6b91327678f013dc082b1708896e9545d340a60dd8c219aa5a96988230d216155a99805029186dc9432b88752ab119c3c12153a2c2a61609c2edd56cb6bb1e63ba4605af5aa16c5bf900af5442be2a5f1bcb1ca6a2bb692b3432614c69e5566fad884b840613b71e630dda48d77eed4abcff1585b1310adbc0d1c933773126ac35326e2dc25da91351823414419b48c2b907}
\pessHexLine{e533fd9a2d4a74d7f05aa6b6606c4179fbf53fcee114befcf5f94fb8bbc1b76834ccef19238ab4c10a3a373b922afa1a06821a1a30bd2f87a0c4cc82917961c9742d1bdbdb4f19d0e551c07cf9f4f7603430871e6c1be40ce20fe4dcaa4c97e9701654307abd15d2f44901e07b915808a8e8e312239242e4212388f8d81aa19ae131279503f88364b1a58637bf4fa1d38624d1929fed24d5bf46b356c8cf9416}
\pessHexLine{c5e0c49449d358e6a381b621513995c59a4635556be3d2cb29c56c3b9fe972f06a411f14e08c089c517585215a0d742b8a57e5e9ee2128c8b821b5e3fd1c228d3828d142eef8cb5a52315a0167bf40f0803a66e056f0b30a3e4617c2a56eec38112625ace330874c940dc20826f46e4deb5e83c0e77aa953247f3f8113a92aa78068747bd0793c34b6e3c837a27b909c28a66d9cfe5b8abc141f26bea7a2009a}
\pessHexLine{ed6702bc0883a349181c87dde8687472f2320ce885bf23d32434ef26a3e7f4203be7a349b85c8a3ba28ec380ec7cf47cad6257135cb8cfa7022e9d85f3dd5fc4be4e43557400f1f7017c7187fc0b411db4a0104010397d1ec348116e73b98c688d403140fc24843e2402480a120e921e0551138ffe1701ae2bff22c4c5685345b2990eeeea65c73f5f0144b9b0d8dcbbe8449978cfc8615094cedffd041b14de}
\pessHexLine{ef4e77b916d4f71fdf86fa8617ec5afbefaa2ddd77ffa066754c4cf2e1a109f1cb3944cb38cee8f6eaa37eaa72e69bce378cbb6372d5765c07be784443df349a3d3dcc886e8a89ac8d3ba6dc4e4587ce093e78ec09c07d22c19e03687e7a36e7037eeb3eb227df5527796cd63e18b78f3ac7ea6373f05e7b59dfe470b17bfefdb75d685fb55654fcd89aa14add3df40feb1f504b030414000000080000002100}
\pessHexLine{19ff45ba59070000331b00002e000000416e616c797369732f515241434d5072657061726564436f656666696369656e74526f746174696f6e2e6c65616ec559eb8edc3414fe9fa738fc4ba469a0150269c520cd0e8576b5946db7a2886a893c8967c6dbc4ce3ace5c16f10f21f11709f102bc096fd227e11c3bc964663297dd96b2d7c4f6393ed7ef1c7b44962b6d602059ba2c44113e7f31187e7ba179ce34}
\pessHexLine{4f868a8fc722165c9a819ca47ca80ae3897d14172c497872ae58e2791f3ff8089e3123661ce215a3078c38e1489697066795042613d0aa7ac11f33e550b08c835deacd954e7aa0b961420a3901a647c268a69750e43c4632a52d0b268b39d7b870220ac37511c2838f3d897c8a9cc51c2e1e5f5eae0beb792ae7129e974c9a321b64792a5048274635e896ae0d0d53cee450e8b814a6a1b5d6e9187b2c639590}
\pessHexLine{d0edc1574abfb132b9fd5fb0f9855613cd327a7c56665c8bb8f5d89a444a342e6a492cabe94b36e62f75c38d960cb430d38c9b156dbd7d3a81c1d36f2aafbc123251f321cb739e3c61e98c179e2795ac5c33422f15685f54ddf30a6e22955b33646cf184336d469c99021e7efe097d6d2c78c1e3af786ea6f019cd79cc182d46a5e1f03a55314b4168347f190bdce3aa1d1cd63ca7a548935a5b276a9892d23c}
\pessHexLine{01695f37e3d2f3664c0b2bf1cf3770026f7ffdf31778fd8cffc8b5829b2bcff3722d660cf74ff818462a595ab2cec5e0e750c029683715803fc2c8c39753a5527c4bf9d8801693a9c1b1738cb46ad52dbea211c77013c08907f845e2833f1709da41e3601f7c81bb13378c70699fec1a0dbe0b3196da203465c2c149d1daed36b05c01785a606aa4f9f46ed4c1ba1536ad4ebc9e4a74bc33c04afde315fe5a48}
\pessHexLine{f814defef6079c0af33d8fc1dfdac41ae306dc0e2bce641d64312e255c43ff4bb81413c9131229e494411ca26d664eda7c4d4bb86ea9c94623cd6750c54e8560c8eb7e1eb612fadd6179bca2d6507e77c8a31fe7983922d7942497f8cb49d000399084414896707fd77dd9d6f0bbd2a0598a7751725d476519a2478b7792bb5bf146dadd2cee685b7019e6f22e1232da2407ffe6a48f31bb45de8a1ccc4fa579}
\pessHexLine{064e7732468436869fe780f056db74851af32ba7dd054e74e26f58e3b06580e64f987506658c6c67cc1ce7b080555359152e6332fe09e8b7bfff4d0ba820563b11b0f83344d413b808393d58cec4a25ff10cd5183d893b1359884bdaf8b492b4aa10e14a65b8c09deb8c24a97a285318b3c29c3f062bd27510b8fdfae064eac36889bca70cabcb748e42d57bc217f0e8a7392db023a2383721d6705944e41094}
\pessHexLine{2fccd51c9f23fae7c2d21f2d31b86381216f770b1ac648715d598870157c7f43f7209c70735e8cbe027f5b64670204e3c63cc488c45a915d5b996b7500f41c5ee3488ff6a4a9c8b1746e8fa7d8a7f016bf0d73874691828617944515ef7e33bf3ed16c5771b3b491e5d9232e994a227e8303516ad0c4244129c70ab3f0903b716581bd1b3658e9125e4f3991f2058b0dbca4ca494b6aa2b15619257c64bdda61}
\pessHexLine{a8ed4cc1fcb5d95591bccf1aba3746fd6d745fa5f76985401d20e17762e67ed20e286a8ae6269a60c1857e0d484dc3b18333d62d0bbc1b7013d9ef7b2019440e37babba508c3acdc234bd06ea7ced0252f973947b043ef1b7c82b3abfd9dc4d79a7af723bb8845e372f8e72ff0377a261c3a0bead27b07e32fc2873d7f113e72ff1ef6e8f1514008af32ccb4962a20e4562c772a840eb8a66e7876ac6a554f54}
\pessHexLine{4adb42874f57e43b0ce69ce99f9df4cf82ce0ec9a1118a8e2567014b04c22685b1be60abb430c45c4ef4404f1c76df1276df92f6e1c30009aa827270b95bbc87db23bb20a053de03784907369ea27e3c71873610059a3117f88ef22a1c6c1ddbf8028d442718c334222eaa45a6f7b075e51aa1d1452daeafd31ef2ba7ae208c474fe22187ab371d4a358ec8ef81ff084782f4872d69ae1d0a5a108f10f856a70}
\pessHexLine{fcd255cbbb20b376235daa2678224d073686ee0976f7813a47c8b3114f2a75ba83763b4c67c1b16b6181e153e7dc4ec721eae16131361fce8196667720edc2cd19d6f4da9b15f0cfc0a28f6dd888d422120a7eb01e205550835693f8c89c5276b12af93b85f45c0f71444cd5e63dd8485454ce8c39d759757b6307bca60bba57c8385f6cef39628528b663f898c87f87a83f3a7aa98b8c5a5de909ec51e37fee}
\pessHexLine{54762ad174294752bccf885eeb48f7d8aed7295b6fade7bcaa627eca7bab188c589e23ef68873d5a357d2b2aaf5c691bc87621c292b6ec01ab4b94bb9b585d5ef6ec3de4eafab221f48810f3cb5dadf124b42513ab5f99a1405822e3b44c7861499beae80a695de37697b817caa5db7f8f8f96555db952acdc4372e59e9abb374a91c7106bcc82c768925768aaa732e10bf0599320d5fd01f8432c2bfb8a8533}
\pessHexLine{c1872c158d29baab45e5933db5a2ca3a5d4a9738d5a2c3a944785927502b7d7688d03b58587bb5083683c6e9aaa53353cd518ce9b220e46f0384bdbe1729765e6b97f705a03c29b7314d1d5d5e5db4837457d5c824552ca13b7e96a65090807b7a37fa1861db97efd57b7758eda2fe90a7c78c6e67d782bceb20b6416574c9d740f6aedb1cc80fb2e4eeecf800f9605d59efbbd134d551e23e30b17040cd6ee7}
\pessHexLine{ea63029ff6ea1d80885ef7a64d0a785c26f4dbf5a9d1bf504b03041400000008000000210057c94687a2070000c31b00002a000000416e616c797369732f515241434d5072657061726564436f656666696369656e74576f72642e6c65616eed594b6fe34612bef357546ea4c5e18c1c27019c75008ff20426338e156080351ca24536a54e2836dd24457982bd050bec7581c51e73c961f777ec3ff12fd9aaee}
\pessHexLine{e6430f5a9a2009122033e391c8eeaeaefaeaab47b7c53297aa84cb8ca5f7852882afae2f275f5e299e33c5e3cb6c9ef24b25cac5929722729ca74fde8197ac142b0e45c45291cd7d8845f11d44a9c8737c0496c550f0a8940a3f52fc226406339e48c5710cc501cf2219e3d4009e3c7532b6e445ce220e579f4ca79bbb3b8ecc7906d7acbe5272aed892bebeac965c89a8f7b537f85aaaf885acf12d6a6287a7}
\pessHexLine{2ce15f2bdcc1489b489e2422123c2bdb91fe4b2b8dc6e0b5c862594f589ef3f84aac6469447c55b1acac9697e91c2ebff8ccc0e1389944bb967955b2191a5918cb1da7e06528738dc292ad3fe74c9533ceca02c6ef3da33f8e932bb1622587982710f5146142c139d0c7359f177006e717f0f0e37f9ef963fff4e1c7ff6e2e7cc395bc4c4aae26e80870a7b8728a0e62cac36fcf2b91c628a095757ee100a4bc}
\pessHexLine{846595962437c7119acf27322b4a340fa6dbbad815dad13ca64508f82e70014dd07203c50bfcc075ae7e2418911c5680d73cbbb477bbad1d0d64556a750332cc23e23d81af17dc720af727ac53be868cbccc886e2407aa821750e2c42a53b2ca629c9957b3140913dfb318294cb4e59aa57ccda2124456f2395786c5252fca86ac24c41096b501a0294b70e796a23dfb0dc8bf33e4691d21d8ecf438ce768105}
\pessHexLine{00976cb26a8ae366acf5dd7e458c933481dd4f451644ac285f7cd2acc5e8e701c2eabe8b00e1309c791e4a469a344a19f5835424467bbdc46bd69b51e4c48023bec830080b70d7367a3c70d95c714eee9032f59a5de1e1efff84871f7e323e79e7668d92fd752096bebb0e629ec9a5c88858e738c7f34502460af2228331f0b4e0f0ecb68b427c8fda2db79d1716398f1e53469bbeb528b8e66858814f68c7b0}
\pessHexLine{896ba392875f4c6e5049eadb1f9d211a9d86e81a46522974d5266d0f294b1c9968460d45c154cf9b348eec5b3331fee72b961e639a6106726313ff2efbf7969a0070358026cca7b0f68ca7ba5c428acfee2dd55703666c6af1c70e591a4f5236a7d1a3a211d72c185678d2ebd5777b2d6e89b3633942bac648de17048d4f1bf994728dfc6170da8d7a20d97ad2f168e54168b56d64130c9dee3b6aefc5b24b40}
\pessHexLine{3d8aee6cd5aadf94a2c74ce83261bbb576c58154a749bf91eec0edfbabb3ba4f048c92d93d1462993390597a0f37668dbfc1095f87a8cde07ed75c05cd27090fed30adf40902df2a7c8b15169b2b1b95007bec085517eead4947628b16195678bfad3d962fb4abaae1a658c81a760137bebbc02fbd688144c9250ced8b482462dd9785abc35b60658f3f0da3888d48a58d018c56ec684ceafbcb871f59386e86}
\pessHexLine{52af6fb7f2b5ae3e6c800307d0d198affce184e8eb28f31baf6b381b0451f9230a4e417df591d5c69d4104353e3efcf02fcb8745d1ae7c4eed1dcc608a13178d0cf332a2b4ef2e6a11970b1c383d7167a3c81b7df0f08f9feaa68875cd7fbdb70ed942e659f61e5184ff00754537b9b8486756e38afafca226a811a0433976bbb21a97fcb2b5a12754fb3234dba1df17e853e3529c42516073c270246ca689ad}
\pessHexLine{5020ebc3e3e2e296b2028671c6a9c732ffe884f90af73728866da6c20ce613cad87ef98fcc393c7c4c2c953c2fb64f1c07b91ce86517a7efb784d560fe5c1cf740a737d8c829bb1cd173fc61f20e0c61922944cc8dd44325d7ef977e7f48d1dbc183c4abaa34278926076d61ad95a022801346f8dfa8c60246870afdee313f50a2ffdfbff5bcba3b121eeea9a97d63713cd135c14daa0cbe858b8fa8a9b6f517}
\pessHexLine{13ffb74d0c1d9c8c271d9cbc77088f3f34660f5999bee2b8dad5ac07cdcd4bfe57eaa1eadb2d94c83a7b3563ae4a0223ee6766ddc62935ceea626450c390afccb9e3b0a206b5615b69c7408b9bc8025323533160458131d697b3937a341e8dcfde7bf7ec048930f6be39f546ef9fd46d8ce9fabeb0097b070ba36538d3d5eb17c0c574318f270edd83502eadb244a2f041c3718ab92a5904a5625911f23b9dab}
\pessHexLine{287fa10b9c155342df797d7f6730fe5b8bf11d06d75074bdd6d5d9bd831c8a6ddfdca16f528e2db112f305d64678218ad24cd1330dab4e4f1ab197cb3c156515f3e702213022bbf5a30f1c47e82c80d57e489330335bbfbd429a37769e3b68e8b6529e3db22390d601434b3f04b9e473a66b42730dd65d4981e9724401d867624b604f82052348f47dec3d76a8fcaee25974afefaf1ea92b212b6d5b40ca3e6f}
\pessHexLine{d3de80e9ee1b7cfc9ca509dcf5ef06a6649a62f5358f44ae24c697cefd24b19dc3ec9c866f9f327d659cf7108237c16937df74861710a3500a8137c1f8e28ae55cd94b5ab9243941b490b2a0b60643ec6331273a1899ded63beb04dcc37bab4b8dae6f7c1b5f4f0eb6916cbb8d8cdb1ea70dc0c7bbea50ff758bd1a9d76d64706dc3a2af536812deaea36c1e4277797a78d3477674db539ec90949baefb2d666}
\pessHexLine{fc5ee7870dd51c79c4155a8e74d5f661374797aec20022137a72e89e57a428c3dcc5920f297171162d3a5e3fb5bf71a0827f04c7ffa4f7af7267c7b6efec7a00b4191a0cf47d1c06384f256c9f046ac72399adb82a0f5e6c0e515c93dbd95672c04b76e2afe01acf9e9dc79b471ab313d6d9b054157d6219c55e9a7ef6fd9aecff504b03041400000008000000210090eb581d550b0000932700002900000041}
\pessHexLine{6e616c797369732f515241434d5072657061726564436f686572656e74416e676c65732e6c65616eed5acd6fdcc615bfef5f313d95b4562b69ad04961319d03a5665c849f4e1d8400c99982567c589b91c6a38bb2bb92d50144591dcda43d153911e0ab4057acfddfd4ff497f4bd37432ec9e5ae25254651a0320c2d876fdebc8fdffb9a951c674a1bb697f2e42a9779eff864eff1e747317c0e79f2584d85e6}
\pessHexLine{e7a22357513dd13c9fe865445a645c8be8b18a8516a979ae0c4f5693eea5e78938113c5213d3e9e4c2042a3352a56ccc2f4f44f899c84ccc1e6c6e6e36de1d08aecd507093b3ad8f36f1a7d3d958ff192bf8b2982723a645885a5d7559e8446223a5675c47cc689ee6f030eeb2914ca5118ca3282c513cea76781ab1941b39156c2c48e388e57c9c01814c9989053e0966f83011ebb91011bc1797229c907c09}
\pessHexLine{9ff5d8fa4627059a3ce3a160474f4e4feb8a773a2a1329cb43f815b1813cff3203f31ba573fbe278c2533319efc19972049627c66ed1f2a82d1df0888f51afcf449a8b0108491ff69273a5a589c7cff8acb1f29c67c21ef552a6919a3de619487224a7cad4569ea38e796de980275358fa5c459384eb0158328ce100cbed08f86a4bede82a2b27ce21d5b5173c911137689254a5a11a6713b22bcb45882a763a}
\pessHexLine{8902e481e173032789d297849d81342f44c8bc943d64d7bffb930fbff6656aae32c13cf72e85c5dd0e2bd67b6af4e46222a7cc8305e6f55fa7becfaebfff87a586b7b0dc750f46e1c36892b280ed3e627a94d41eaebfff67a733e55a92bcbfbcb032fc9abdfa427c2db4621767f3b75e22468669791e1b207b267363e5f5a28445da498f205e67cf015f600a31ceccd5fa4c46100243323213539e4cc056b9c5}
\pessHexLine{a0818f4c8de8e11b05ea39d07642a9c389343d6295a8730c5d0068a6459e236a0c46a67c4b7c64ce402732358328cc6524906187476309d428bbe6919ce40ca3c28a03d29c0bc27824ca3013d1d3147cc7bc180d71c1aebffb1bebb3d756f35e22d273d8b9664de01e7d1ffcc298872639519314e2e814a229671563917d9c0b13619848127860cb99029d1cb11858c25614a24a7afdeddfd1dcb85cdd43ebc8}
\pessHexLine{f9fabbbfb24dd43f25c9e0c0a7c0c8f9b3aac95a4d0f94083014f7fabd3ea202f7662e670e04e419b1a012f3e0bcb52d9f1916f7b6186eddb26b7d404501f2e7728c18cf4938effe3d470090a5057afac867f1051c29925cd0c9433a71dfa53aef8db8b2a75ff8f6c14a814f33a5a32f309501a3e623b102e780b3df88e8193258ae835fd09dd0db958456854e07ac0c628e1bf809c63ccf3f148888d21ed040}
\pessHexLine{ed82c4200008bbcbb6d0b7c3ab5ba06f928e541235d482f528875ac8549a20b31c123b2ebefb0108b1520492c505e620c3dc1174e29287a6013d6bd15ecf9e66296a10b104c1fc5fe1fa020f814cbfc16c3c753026ec0daf0a4de1f113a6c6e29cfbfe8aadd6ba2bf6be171a426ba53f1036bc38a194015c2bfc701db373a461bdc6d93296b869dfe5cfded352d76ad0010fa9579015e1e858c68431b6bd90bb}
\pessHexLine{1aaa31ef5ca9082887cac48fad9916614c287e5802eb26f8b59433a40b13c1d3974abfb17d8c2d992e94fffd67b61745585244de726ee94d3cb31277d0cf184a26d8a2edab899642df341ad71dbaa046f1c4559be5d96de69309bdad8d8fb7a9c0fec547b438a98aa886b20951867699c153ccc12be95b209f5703a25cc46be7f6a19abeb571aa67ec555de333b71a412b1a888b8034f2f6d2a867e50370569f}
\pessHexLine{34c8e8fbb8a935e06d9cacaa3809f2b87bb561807bc0340210aa16fdea77a819a87567474263b87da8881dcc9b3e6c70bd2fed7ce07d0dad29c5ddad9a06a49b22d54db0e8e873c02fc4056c7283453980342cc8a605b8626c552914dce66a89b12068f09aa7e7f8e2ac92e5dbeae63261b5c266113232a61d34568570504802a27945971c52eb00a11f592af0cba27f4f6926d265ee6ca6ac79f65ce8b88a64}
\pessHexLine{770b60dcd4e143982be8354d5c56651a6310483d03a3478b996c402c3f1e1eb70a6ce20c60700668057bab0bd8a052d5da6c18e4933014d4f9dcd596ffd55a147ff502086badf6128f1fdfc9e35e8c1f37d9a76849cb681f169e5ca2d18eb41ac944f4c4a535a15d75c5a5379e244642bb154a73c5bcb11d5b0f4159efe2e12ed489b9c37c5b31ca137e3141760f2142acb8f77ef2f38adaeced3cd8dc2a8ad4}
\pessHexLine{06ebd39d069eea2adef5b77f64e8378bf42e4e38a14a1249e3dc8a1aa8e7b30c1dd31abe4ba2013c35f07b33412fbc1c8a1ed33e4d19455104be610269074bcf2d332d47aab9dc6e7558ac3a05dcf2312e63e05258675cea460aab88ed1765ceeda526e9c613267b6f37e5d81a98eb93dbf0250f361cc74161eba1866796e79263ca254bbc52d618d7197a3b3b734c6d5940b1e31e550a4b52d61d9e65093a23}
\pessHexLine{a09b31a8355e867741019598b6fece81c43602e5bc588e38ec5508663101ce01799741168692929b2053b3ca931ac1475bd3ace0cf50eabe13fa75339df45f5b78393c032f6894906540a25dfff637345aa44a8f837432f6e929aac804dbcf8a71a372ea49edd4fac5c0073c76c8c949adfaaef56b72f8f7bcfe067870cb7f5d7471d4db6ed362e164ecd879123a39034bd2bf47f2b7700072c855a80bfe52a3}
\pessHexLine{2055692acead56a44422538ed78556a54ce5124a05a435bf3c62b721c3bd8a3a70ccfc50ba61b0ad34f638683d2c7960172dd3f315fcb6e70c2afbaf7fff07121ef8008bc2f475cd178ce3b03ef7002e3a77aa54341d89ced92cb62347274ac9842d901783863d19f7809dbdf4e16ee54685956675f0886d043457011e6765440f62592944af59c5874e2ba23bc0057729fc552af186fb542510c2ae5659e066}
\pessHexLine{50916ce7b4b23a950d69b5290c32ad22bc51af4477ed013d8336e55174c6b861079596d556d49ecd31de22143066387b85f9019d1baaf1f88c4d7200082bd61c5a49cc3e3bf04b0b6574037af36b20564f8f5872a1c07b90a029351a9b97b75c6ab500b059df54ac3ebc0a2093c1044cf7ba7627bd78f7433519c60652bfc1ec3a115d022ee0edccc971f3c9e3d831ff5023fa5da69a62d7216e583a3e74aa61}
\pessHexLine{578e40d362fab9d92c3357dfb9bc7d94f25a07a8a6ecc06dea3b28c6698daf28f8b6df564cd97af50a02abf8cdee1aec4febf4b66464a77a5fadb4d491c77533cc4a71090c4eccd35073835f1a34f49ef98d91b388f296cd64b9b386e475c4b9fb5a777357154bc3b808a7605ac0f428b40c31790cf95026d81a579475bac10c010a938a034a0f746000490a830c0c31f0710a9e95036bd6a926e22635251bbf}
\pessHexLine{f5d5bebf8812a302f22a598ccc0c0841b0928341acba7aa7f22de2e4b0d622546dea6e8c0eeb469ea7caa65d31c3357b0bdb4a881004f3975c9b5685a2f4df9cf50331c5af3e6b13ff21d892d5d3bacac9f8e803520de62bac3aa590a5cdb157ad74b03e79da91d9046e731e25cb6e5b5fdbb5bcbad3ee6191de0f5624cd1187146cb3e65ba15561376b35502217a6974fc6ae7dc1afb3a0aba62fe92adeb059}
\pessHexLine{bad97b7ffac9237be2ab3b35e0eec8b24cdbf20bb5361304b754b9bae4aef7e6afa8baa5b9294b6418e3976aad35a9dab1db0ede7271e5c83170c8689bf08ad397dd870402464abc3609a056c868222c64e6f78b5e6b9f48c6b1b3c6cab66967670335f15db6fd79a35bfed52397850f2adfa67a51f99de8c2b5d39e31f8e5e89dae4ae015728e16f6fc94f7512fa549e96200b7afadcd677d1c21ec1f1244e5}
\pessHexLine{77e10b7d17080732de6e54bf587ec1e4ac15e4d814fd98abba76bbddd966dee5157c6c37953dd1ce47effe7504ada488e8ef177a0a28a04f4ea0abb57f6d51db0862781a3c717935bf596987cea2d1c99c5161d0c8dab43e68035ba89d9bad7e2cecdbeecd00f632d0e77d3efa119780ef41f6ff6f07ff876f07fb3bdb9bf72b5739fd07e505212b317367a0e33d5fd9bbcc07e395d7d44b1251b549b5dddc00}
\pessHexLine{3b0dec25c85ce501f9d2db075b55565794fb60848fb7e7b35f88dc9a01395c1590b7bf095d52629da1e16dda1ce0f36e1c9e753a228df07fdb5f81fd07504b030414000000080000002100f726d8f6f90700009c16000029000000416e616c797369732f515241434d5072657061726564436f686572656e744275646765742e6c65616ecd585f73e348117fd7a7688a8793ec441bdb59580e96aa6c6e8fba0a}
\pessHexLine{ecee6d722cc555a21b4b636b72d2489e19c51b28aa78a0a8e58d178a27dea8e283f04df249e89e19c9926327bbbcc043627bd4d3d3fdeb5fff1989b2ae948113c98a5b2d74fcf5db93d35fbd51bc668a67a755ce1597e6a232ac08c443a22f9a6cc9cdc3326f72a6f9173cad32ae1e916ce68548ad7c103c39fc41f04338ad64aab8e1a00d5b72482b6d34300326a71fce4ed0acac0bae3ed3502b9e0a2d2a19}
\pessHexLine{0417285170344f419a33b5e4da6e92cc881b0e351d72c8b511252e5412d695ca34ac732ead98ae1a9572a81408a303216fb8d21c848646f32c86af0cb0425703cd758e1ea5ac005535321372f9e437afdf422a54da08149759d03b9fbfaf99244335540bb7dd3a0f665d1dce51de1aa863b8b08e96e898c693c1b079c18392a9efb93a80468a45a5cad65a3c0365f962215241b8280ca0750ec10596a6689741}
\pessHexLine{1d9ad0668617b77170f82408242bb9ae192a78f3f2fc7c189220a86a84e4eb8649d3942788b340ed4eab5f74a26ee99c3395e62fdff3b4b1bfdf099955eb5356d73cbb20d3b5d3f70ed13e51c2e425371871552d152bbb538a251a858147b71beb309a9c1a1bd51ba6845df9fd0a3e87bb3ffded0ff0ed2bfe5bae2a585da2b12542b7590021835a891b749630ae142f3bd67c8981855042edf44410e6a47205}
\pessHexLine{777ff9274ce10a6434f8d9eebb10257f417bedd6e70140be8a8dc26842f88a99b8aed649c113fa5062991b08e7b790212d331ed9ef8d5c5445764fdf4fa12af992451151ff104e52d32097f80d8a741cc160af99ca1c396cb8e70cb3e8b060735e580a1fa0cb69d110fd06cc753b3ca204650cdf78f208298c6085f89d0b21729c751471691703d224e38bf67c9ba12f9d658f22884f1c4c053750e2d79d48e2}
\pessHexLine{f3298ce055537225d27397d06fb923b68eadf9bf40834e89c3784409e120906445be8a608c8a00c2ba57734e7d06d22619c516d153ac23714a50fa0da1cbcb5e05228ae21edc51b21ac245232185e73f87d469b850983071c1e5d2e45114eba60c7643f482aac100a64fc0849eafe979dfa17722333939830293e9d1e419021796e34974358331841302325c8f27e3d9f1f188be4457534406a623491f4f47f2}
\pessHexLine{6a1a046d3edc8f6932bf67f2aec85ae07630c285c28aee01c3650ecc6f3f02819c61b5cc1d7d51aa8b7a6297126a086df0e369279f59a468c3b0d2bcb2518e5db0131bc8d6db3ec26d417294b94fa9d78dc13cd2ed5377a646841ed0126bc36b0dcfe11999a516056e546bf836d797d4d0bcc95b1e7cb6adf3613223e6d658e2059160276b900213fc43723c28b2218da32ab436b96297f095ad660a2b0d61e0}
\pessHexLine{abda0e3eec2681f77e67dab9c0e84b94e1ef596a80ea2acb32aaabf4e1ebea70b525498b5c04c9ce7e40c5f5bc29bbb6db76ed3539bfd58d0feecf09547405b6519c2b027792b2bfd502eb8186257a430534c5ceced58d6bf65898bf770dd672cd96d35de997b4c624f3ede6e4b2edb164f98882814c96635b077cb77529719e8b85893b47da1de3819e37de3c7ba265608f71b391b474a14dc7a335318c6874}
\pessHexLine{349bb635a8cb793c06c351c2da93608725ab062148ecc472d9e5c4b65f7d7b7c1aafbc9b3898c925ff08ebc9d6f16cdcb7732c6d42a216db9137a5b2ab3d962b89e6058e253c4bbaa993423608d88e3885b31146601a45580a264723399ecce0eec3bf3c8af7c3163ea423c21fa866426a9e76f8ee9930ee2bdfb8485941a366eb536fb876b3256e7583310e8b2845631e0db19524193b36bb7103a77546832a}
\pessHexLine{4252e1e871bb19c969b270f372d64ef0cc0d3986d534ab532b1de44687f79c154ca688b41d4792b9bd754058f0050eb9b6187c0ebf14d809087a47f2bca0487cf823e6e2dd870f40a207f8fd67b0a26ea6060fad8af6a9dffecdaf518476f91e6fb96205dba68f4268174af557ad586f1b120ac26b4f0aaf9a7e5ee359757bdfa2f982baea407d3fe779515070fbe68c07d29de409c97d299022b487ca38fcfb}
\pessHexLine{ef709265f6fea0a10759d857f704b988960e5c716b2b3f2085ac3ffc9f527bbd8e629ba1f095d4463576448fbd577eb0c29d1fb9cf4faafee2d19f95fe11c1a85516dabe363da2ffe8e17886388d3c1f09c793ad8d9bfa343d7efae31f6d365b7cbc10c1446ade7256c47a85f7d3d05e3b5ea3453967590fb58d294031f30aae50df64d2197b5f3b62798c580e0b20c99cf81108eb52a1ed80f3a930ff97000f}
\pessHexLine{8aeaeefcea71057bbd6ba278bdd19442985e984494253609ae21bfee34227dd0771fa8d19e30519eccac485f6eb22db7c1ccb58abb3fffd54e036553244ceb2a85d9a57d8857cce2b67b8423017d58e3ed6357e65a0b53a6a96484e12346eee39235fc11cbb7365b37dc38939455965813082a6a56ac48ade6c4c2127a32746cf2c78dfa878df61e15b5f31a400f8a6a91e0955af26562c3ea20a0010e038af7}
\pessHexLine{bf1b616e236fc373efdfb6199f6401f8d9b0e797d5fa6cf293e9ff360bad750f20b31795a4ef96ed98641a204aee958f3eb04d8de3cc491db4bdacd3a5dbb6496ddfc3b42d90dbee8873250f7c8bad7b2f522a851d94f215938bfa261e42ef9da8452f84a4457fb1c7769b558d41a1a0d5bc79bf0395a4a1f316bef3371e2f6daf4ddfed9d43fd3570505768b43983ebfd1742dfdcce70f9089bdb59b4a7d39d}
\pessHexLine{b58dedffa4a5ecbcc16e863477936d0f9e4c9f0d187a463cdb7bcbdd68698b982f3f6e84b76fe38628272ee7086844b25753332a578f9bbaa9549f62156cd7a5bdef0486c775f7b34d36917368ec560add4ba980e30d10ff76bd71fc0f504b030414000000080000002100a3371a5e4a0d0000232900002a000000416e616c797369732f515241434d5072657061726564436f686572656e74466f7572696572}
\pessHexLine{2e6c65616eb55add8edbc615bee7534cd18b528e56dedd1a45eb7453d8aedd048d1dc74e9a22c62e4d5123696afe484352bbdab64012144172d716687b55a4280a247d82a0e85dfa26fb24fdce9919724849bb1b2731e015399c3973e6fc7ce78754d9a2d095b893c7e9ba54e5e8ed2777ee3d7cace522d672f228aed44a3e91f1a4a8ab4099a98fef3f7d3a7a546752abe4699c2d52a99fc8b2a87522cb2028}
\pessHexLine{6515158b4a15b9c8e2b32732f9b95c5473716b7f7f3f086eee7d2ff8beb857cca596792516f3b8947b693c96a9903a2e6b2dc5b4d0a29af3ef69ac2722d66355e958aff7b26252a77529709797789c05c11df100fb2aa98554339997555c49a14ab1b0fc8b5385bd55550a952fea4a98adca4aa529cd29c1c4287807bbe57c5031563976b27c49cccb623e49a27452ab4a24450632123ccc63472d9ec52a1f12}
\pessHexLine{cf79100b2d5752976a9c4af1ebb79ef0a9301d4be37cc2e762da0d41f06a56c8c948102352eb4207e3a2c6f478b14815568f254e2b41612d32c952ca487ac5940982490922335556528f82bd9b4190c7992c1771228dae3a2a0d826221735126f89988bb6af6d6024c56852ecd83b7eb38afeaec0ef4aaa62a31e7b783864667e8ed07efb8cbfb673080f2fe994c6a9ad12167d5f4d063dfd12479dca5f3966e}
\pessHexLine{e8e95c4dab7b564276ecf5781267b0870ed5a7a4ef87b282218ac731cef19eca27c5e97d6b4ade10ecb08098d7904d911b2dc6a4a35226cc6b9016499cc24a604239e4965813b57cdf55d5af6422c25cdc16177ff8cb003f0f545ead175284f6598ec1a340b8f15131bdbfacd54a841810e1e1493e18888bcfbe30b3f114c3437b53157433ad731189a3d7849ea69d9b8bcffe1d04ab582be6f8b74bc3c3efc5}
\pessHexLine{b347f27da90bb13c0e82899c1a1710a1c6f3f71f1613b124365944226c068e7046b6377bb2777355c1e4477654842f6425f42008605a30bacc508db2b82cfba4cd98d9550fc4913820f2e33584a04fc5337e30146e039a1db1cfe9959c0c05f661aa607ea1d58ab8745b5a5ea2ad07b20fc9eefcbd996da381ed0724675a47ee98d1e6aeec986fd5154c63dbce61e6741faedd7078284e4406c5dec6b6c2a7e0}
\pessHexLine{f1b60677fce49752e7c00b8d918b0ffe69d5a51b9931833b98af8a37552e63cd26055dfd86cc7625b12a99c7f94c76a4b2830d92d2c6b4ed3c0dac0adbe95199d5e9b0ab9963cc829dcab34abcb00b7c194e543c2b1055b6ac1aafa3847171fe02a27c01c63446bffa5294f5b834d48428116ec433e8f5d83e73f7c3f90b6bf1bc9d9591a7a0dba21933da13fffb5b5f616428c001003e5030b47862c29d0752}
\pessHexLine{23e9d0ccc15136d8613976cb4b4d87cf159ef98f2eb525778c4c840a972a4edf21b0cf5ab582c2d99055db57e78dc6c0ce3a6ee9131e362288cc41653914d79645a4e5146bcb61cbb07bd252dbf02ad22640cd281070a026b57c847825c231c569e7635da7b7186b6690ea1a18059b66588f5671dac29647396afca5b7c79ca074292e3efd9720e1d33327fe0775ce8161f446bbb6c3ecf2f61138b34bac7881}
\pessHexLine{fc80632d60d7b89bc75884f88ca74991cff41d3d130de013db34898dbac8e1f8cf3cf2c3cec4884f3914f833420e14c92546a214cecd67c6d58853a208d161be1c18756c4e2eb74d3e16c40801893c8b938a45cef35a992de9b9093094cc98e367c297a45355dfcfc4c5c77fded41dc5b6f33507374fa2fc3c9c204e4f1af19eaf47875bfced54439e3b1cedba0a661af0a3f64866cbccce0a3778d3c67d8545}
\pessHexLine{ce6bf8e680770e4dc0fefb001c1c8a9b249be63e6b6ca7cea7453a316c594f7599445967089cd025dd0d29c1408ecda3f0deecb83135a47fd96e4001df179ffc49b4e0035cf6556a45e7e064f3f89ce18a7d21d3525a8a02a93ce5ff67a31ce9f8d3e5f54563f6c1ef9125055eacee11893efd87db6e2bfd16e506cc0d987262f4630b4eda903411c68b23cdc187f363f7c4883187cbeeb6ccf5c0b0b7299edb}
\pessHexLine{478d54c8c2e1f9b0f079c7903cafe24573f22d67561e14b4cca17290e4c35acde615f1d68ca4728a8161b3e766101af6a4177108bff8f88fce84701fc18c5a1ae5bc38b56632dc107d134e0626d79beaa2931deaa12082452e8f2db04564c56c968d91be4e9a32fefb82b56833cb87346e4143dbe5b195064119545a458be2d4a020df312a1e8bba5470e4d7a9b6dc13a6f868cab9a453688ab6a01b727146d5}
\pessHexLine{9351ebc4d47243aad2025b90992ab446a5688b35af4003d427693de142508a02da41e198ba82d0547aa053d59ad20baad0f65c8586ca0b1554321f09546a0ed11ca3467191ab855f16dc6c664e56d477c9818f790dd8ed76d32d3028f6acc15071fd5e811a7df7fafd8165f0c63571902b0762306241770d87ec2b95119bd934422597cb997184d08f09da81d99cc4365e0b32e128af290d0bf7ddaeccd7a067}
\pessHexLine{6b447aa256110458249e71c5e331ccc2751b70e817a6bec6a17aa1f06877d289012f189a98ca262327f79bf645b9a1e8d54619e715761b1c2d1bad322091336b0ff357b8a34cff1abadb1a0299e9249571fec03668be557677b27579d5ba2253f392143bed4df6c78d64a5a90eaee2264551f92ea9b45b68d84c0113c23055d3ea4db2c0770723ea2bc0df807775659a2461522cd6e63cbb320dfcb30b5b52ee}
\pessHexLine{5c5b729f8de345e3b854e5a55061406153302ee4bfa42db4c1fb3b431ad602570b7d39f8264841ec7a66c8fc76acd7ae5a3567f9060ed3a62126932016c25df44c9f059174e5252f490ae051090a199b4650717dee95c35ef2c7fd02eea30cc56335a202dd8df1b5b4019fae91331cfb25c9154d204863a71cfa6d0b301da789155e24aeec2f5d210f2f8b6aaaa6cb29ce57a3729d651e079161ae9351998428}
\pessHexLine{8b179cf1980b48c6eb619cb759b86f213626cd65b77181139c8f0eb1d93e24f539ae0fcc9ddfab7026431d90c66486623e3aa03f879d54de6aaea348dbf8305a733b52f6497b7e61f734f738705e5411528fa8d0236c3e677968cbeddc34c2f1fb3bfaf3d3575febb3e873389f0f3738eb31c6d916a5434d8ae57216bf550efcc4ee71d3cb6f3af7d04adbd80f283cc7a93a47aa44af1354c59955417dd88ab7}
\pessHexLine{d0c08645914f2818db80e935fc4b96503096b04bd7f81f8937e0d5bd5c2d462e57b10ada446d1257b1b72bf7cf37b232cbbf4949ae97886dc31fd3fe6158e00c8ddcecc0a1d2c5077f5da13620fabb917a4bb6e0000c69d976641b803231e7aac0260dbb219ec8381d954b5d518ee26568279dfcec246b5b1c14112105baa722a77564143bc1771a0abe4ed2d981ba6f579a57c609928e8f8e041efd6035dc92}
\pessHexLine{f61d37b32d481d07bdaad0c72c3313b59ce7a8653d46ee5a565a8dcd14d351eef40b80a81c4fb9e4b6edaac8a7676207481912a62bd42071e84ef9d597034a6edc30506aef7ae580b3c25d798c6ef2a20ef0da808ad4f9b6706e72a90606572aaaf5366d028fd3583fe69a89d7426b6618f38f9b7e7ec8b507ad492502533430edb7e6488b026ae8b53b1de34084adbc5a877e09f7351c1a961a4bb2b2bdf8e8}
\pessHexLine{035ac19bba1d0ebc95cd894a6a3e44e5921698e3994a0c87eb545b486cb3855deaacabd791408e6298815e8a5c9a0a9fe6cd57c72eb7640b74b24704c0deb43da57c044167e63d598fb0e508f64aed8ad0353c6416d5b95a8153efe48c675dfcfda652be9eac1acaed604f6486a35646764564d881ac174509575ba96a3de80a6c4747c12b8d3dff0edbc2da1a020ba5cff0b9d4054d83a6ac1943812224c5d1}
\pessHexLine{4a16aa25e8f98aaf2c6d9465ad1e88e091b109dbc0e4168fea6c2c35bde3de78197faa101f44594fa72a51947ad0270308fc892ae9f1f3c393bdc5739853407d1c638e36bbe08f008662a656c0a3e736649fe4cfb917c385ad951a21d75d8e114829dac2113fa4e45b3772f18a38bcb1c0df836077bad0f2c464ba4943de491af21d79844919b6d5322f9547841b070463e6358603e66d0d89ddab3852b6197b}
\pessHexLine{a72f70e92ae75de1c1cdc68516bd77a1e18e042c6abaa72b986b8ba8db7caeeb23fd7beb6e1c75e1020c3f97f9d870c342dae094ff80cabda5df5e6ad121b72509bb47442f66a88789456d20e03e43714abc9b9f69c527304dd94edb6a297ac7a2cd6f055e2946655017ad6e75d02a840dbf020b7ee5c0c296d08a5f3cd0d2a663e7f17f358119a703cdee6147b384963e3cba784027e52a95df574105f44a03}
\pessHexLine{86726bc88fe2c9a4bde8b5a9bdf6e1019fd60b3d26886c27be10877d522da7c4b8bbbef8f0bf5ffda74b15352729c741add1dcc5471f92e63d7e483883b632eb28abb7f4a3fe52c8f48aa5532553a491c0cab60cab4e0bdbe43e4506469f3b6d5666a88bb89eb2cdf1e6032bafe5ddbce22d4db39b1d9a124539031873af9c6a302a9ca8814e144bf34990e4f701c042fafa8a117b46834012acdcdeebe669d0}
\pessHexLine{09fcc087d93e0ee60ed9a8f6c8ccebd44d6069664c0dcab6eb79c97c69504284640b9e9b99172be4e6389d9a346f6368c47e5b9133a90ee8bf2a8a4cce625bd25dffeb0172c723c1cdbfb6cfd159cedf3e8d8c8a1e7bafd4b935c967bbf8e473bb947c74c777782316ee2fa0827b459dfbab29ab3bdc3ff831f97706ef3df961effdb59948a8c8aff7e9a3a5eb7f12606dcbd0188a9f45f4f15207971a70f9d1}
\pessHexLine{fefe4f5a26bcce8ff356dbe9e7fefe211477ad9346e6d33977de41d06f0a39e471bb984e7f1048b801fe6ffb62eeff504b0304140000000800000021008a7c21f02a0b0000f425000028000000416e616c797369732f515241434d5072657061726564436f686572656e74546f74616c2e6c65616eed1a4d6f1bc7f5ce5f31450f5dca3425326e1a3b550029b6aaa0b22359960cc49016c3dd21779be5cc7266}
\pessHexLine{96949216288a22686f6d8122a722971e5aa0f7de937fa25fd2f7e663b9bb5c52b29c1c5ad481cddd9937ef7bded7269de6426ab2c76976ad52d53f79b9f7f1f363c9722a597c20e482caf88590539aa55f509d0adee928a64391e33399d2ab972c7aca729d900f7676761a7b878c4a3d62542b32f8e90efee974b61ffea8f363f28a8e32f6503116b398e48e1c51749a67299f90450a0875c24824122619d764}
\pessHexLine{6c59215a52aee065dae9bc82fd846663225924e64c5e13a5a9662455009d6562011847d7060dcd7329aed2296e7b4c512aa322d504444210c9541a17f83b499566b247521e65458ceca420c0221119230b213f57398d589f2079290a8e128c69a485ec6482c6041e1520250e69916944e1d1531ec3b3a62957002114232a925447494958f53bcf195585645314bc504c195c1cd43f676494720aa2e60955ec21}
\pessHexLine{531a8542753b71fa9d87db9d0ea75366d824c7cf4e4feb46ed7444ce3890859f98eca7934f73061c08a9ecc64941b92ea67b688a711a59ec6ed1e2a82d1dd2984e519f4f19576c3fe5f6612f9b0809569c1ed14563e515cd9925f53ae5b1587c0cd661f1713a17bab6627c44d5960e693687a5e7222e322af7c117a20408586cc780575a6807575979e97da4b2760e4e1d834b804ab8e09198e685469a44b1c8}
\pessHexLine{ba7a26229a81238063f168e98daf84a6d97eaacf5944024e9e909bdfffb50b3f0729d7d7392381dbe3b0b8db217ebd2fc6cf66453a27012c906078c9bb5d72f3cd3f2c34ecc272cfbd68812fe3829390ec7e44e438abbddc7cf3cf4e674e656af8fd726679f80d79f3827dc6a420b30bbca7568a25d81939277b00fa0a980158cfeed9c5f2f91c9e5f08cea6b9be362f7e63afba012f5f8e1ccd25fe80c2d219}
\pessHexLine{b9f9ea2fe433301199754910c1d2797d89672598d3d30857650959ae56504b3c645118983df3efa736d49cc1792937009c773b9d988dc988c1ed672eac918065d9d278a726780487185166e4bbaf897799d7fece034e3c3172562dc34e30f78e442801ab6704840186a504be863b5b48e7c1006c1d988b68bca77293fa294f754a33a053450087806bb8f9c0f1b4ce7938a54a912041ee0f0a6eccdcff84ff0a}
\pessHexLine{0d0e218267402a916b3691a9aae020092116615d3d0d590c4364970c407a88aba8800579533bd22367200a84a73ee20b21ae2b26e72cbe006076058191dcaa002bda9234c89818d2eb54c166eb154137e8216a5303443c7dc4c6dae4950351c894c93baac57903244dc96605e3d1751ba4f59c762d8cfd4194a979b6a207c6e3cadd0f32e457a69344832c479042ac40419c91583af1acf7fbf0f5d266ad6326}
\pessHexLine{4f2101838a307cc0adf9e3dfc9905c5a8cfd8cf10924e10716b57bed768d9a0224e5b0200a452a4c18ba407fdfd0fe1b5e2dcc0181bb8a818b03ee12654c3bbd90f5641d1c45a8cfd9b5a53673ab23bf6ac9fb656e7042be8e5f403224c142791a5da3460725dba00ca62a9834c824a3f19e06fde0c38ac818dbb487975578792bfcdcdca9869b8d6a0e6082c8b0eb0ee478c0561de04251aa50b54b7e15b82e}
\pessHexLine{c42b84b1e87cf237ba0ededb72d8ba64ee4e1408cc8b29936954f5e011e804b4f3349d6011943b05d6d79cba824a6a3d30aca9fec84074c9be6309a825146e5f8259d35cf5a216526c5069f2618242af298b0d1521fc97cc2ecc591b635a4265439906985829d0ee615a86056325a324281d63954e73a8e5b26bf206d62e3e2462ca26d4dd827604d6c2b762a8d8d31676a758fb327353d05d44a1f75177e024}
\pessHexLine{05097c850c5590291e4c3511991c66b286b5006005bd5681c35c8086daafbf25285df40497c4fb5fb9833e7682a7e24e2d0cd828f03671e3aef100cadbd86c9b18f9c2a8c614821867fa1a3c6cf522d9d8b8813cbc0e7ce8c22a4a6315b5261aae629f01fc7e2515b7eb31544514b1322ddf479fe99a34162c631e2a32951bc05c10f4d22636c53d6a32d3b40f409e9d036015649dd54fee65f520c1c78139b7}
\pessHexLine{ef511dc052f0ec0af5762cc538cd589f5d592dda559783fb536ca3a0218952a83e83a9adff7f09f206b327bb704796564347b2146b947e5120d62710882ce35b3f185d5f4b048f1f7b4eb6c9107a5fa4ec02c7cd1ffe4c96f52ab49a783bb3cc86f1aab9eb468533e084dc2101126baef49a1b0296dbeff617cc6c040a22119198e5a009dd2923709441c084b62ffb2f4bceeb92723d236f063a41188c312602}
\pessHexLine{e53495f8d0ae4d17c1073e234f0498f22e8591097390aba4147225cb6b9f178c9b0683edf71f7927ba6c94001a0ac0ec6d281aa76bf81ad2b74eb5e24ceb03e28909886b1ca9ccf046214fead760606f0139310d82d5d932f5438b9fa1ff8466c80379bd6429cccd7460d570b52e01e2676aab6c5fde18b495141c81683a448f827202920be45005c8c5a2f226c6f068eb092bc8114a3174425c3623e4f0b22c}
\pessHexLine{ebf10fe00a4102fc318cdefceeb7a610e0424e43a86bba1bcb820ad59735aab56cf643921d5163b456791f0c6b7c74b782e1365874d0bd7457c13aed23b35866fb5d02c124727c861664b865f86fc100e010735116fc11e3900bced9c44a6584c87000969a9c056f50e040ef3887f0dc2d49ec3678d8aa88036496444deb66fccf949da83dcce2a01799f2c9067c8f96082ae76fbefa93611ef0000aaffabae4}
\pessHexLine{2bca71bebfb4002e3a730ace9a8644e3ec54339c63a5444256c07d04b194f1cc00e72d4f76cd84c19ff26a75ee915c74da56c13d2eca1b9e0ba844ef16817cc13ca8a6444cc2108d4c14d036080d5c14b1b2d910a72b6a1a5d8770499922a6dbb527cdc6b7ffaedef344439cd318480ad6333601555e38266e6db802d7b84148c6b6c6bf49f356c6608f6a615c3c63942f074576c0e75cfabbafc95e1c4ba82a}
\pessHexLine{986aed027dc8b729cde3ddd0e27990b76bf3fca923e36177eb283a55cf2c7bb679d9b36d6ab536a87159c1bc6b0bf67d35614b29732fa5d3ae133568ed3e9b7a86dc38eff66dfe4a780d2ff37883d629d39c3c2469cc68f609cf0b6dd4b8d854053462c7ca2cce0e91eee2d2266d5e94986c139de81af38b9279e3e98ee953f7e9a2a98545b7d1d47b0e5b0e1b3d36a9d7af931b77b6d80a0705be460cddd420}
\pessHexLine{cca518d1519a61c95eb96eb63ac036078c64faa27d023d4988c2395383ed5da3901c2cfdab69782d4263282336fe45a3e3ed303603d4751e4da8b13d7ec9229be3a79db799ae2cd9b9c3940505396a1b0460455529fdea8c9a0a3988d339a61efc69665fabee8dd908acefbddf871cbc7cd4dd3e13d07b6b5aef9ee3be47e63d72d423790fdc15feca5e29bc4ac4a29644063b9849d0dbb6219f5438bb2085c2}
\pessHexLine{ef6e89dc901ec614928dcd0f5f3029bc175a1f84a0a898eeab62eab440707420ed27988a5fdb7cd42ca97ffee14796e29b7bd6d58e68996d0fd13a27d0a6e610e3c2a9e0c2256037885f6e813491e04a5f10aac921b67409e513b69a7cab55b8adca2d0a9777dde9828f4516af997a78e2eb863510857a38d209ddf74febf9cbef01416bb16754631b888dde8646f70ef79346bdfbeb8f9c231e5687e5f1a681}
\pessHexLine{f89ed6f879eb5e131cd842dcf1ca99ef7354f63ad5dc0c29f0f88307e5d4cfb401e6e3398bcb0f9d2b130a600e787cdb99c16cd3eccb692c54f8fa2e93c476dddd5b6fc1d5353cb6abcb52b47dceb7ff3aa631c8613e50f7054040bd9b9d8aacb00aaf1e04360209d6b8ba5e8e78d639d0aaea8d4a63afd4d8eab5de42036208643badd6f41a6eb7690867094874bb9dde6146798b87ff7f78f93f35bc1c3efe}
\pessHexLine{5925cb0e3f70f34b527ad03bb83e8e21cbe270d9f4de32575f13a05c5967ea305bdb99b20eac63d55692506b670b36dd6c4e35ef811ade7fd42db14588ad7949479b2ee97d86b56bd3af53377e3d6ab6e8aa974417f62b31fc6dfb1f80fe03504b030414000000080000002100f40c282dfa080000861d000023000000416e616c797369732f515241434d50726570617265644465636f646572732e6c65616e}
\pessHexLine{ed59db6edbc819bee753fcc5de5089acd8db45d1064d01d96bafd3ec6e0e8e1d67038718912369b2d4901e9292b5c1de15c5b6373d0045af8a058a5eb4cfd137f193f4fb678614294b39f4002c90c2b0cd19cefcc7ef3fcc50cdf2cc9434d4225d16aa183c7e323cf8e29191b9303239bc927155aa4c07ca2d3b56459919158b74f04ce9245b1c883c97c9b148e7b2088242965196f3069a89ab2732fe54e6e5}
\pessHexLine{947ebcbbbb1b0477767e147c4435e99db188418a64cd82160a4be36c2a8dd4254d453aa644c659220d283f9dca4292d4499e295d165461544e25814825521a6766214cb2534861e2691f64f225099d90d273ec97fe455094a2943436d9ccee2e1719cd45aa12cc260db7011d640578b024a054419a4905ea58f299c9408fc94c64611940ff14f6600d0acac6966c915526968e3fe8781906c1ce9d20d062268b}
\pessHexLine{5ce0f5a3c39393aeb98320cba5a602d283d7be9a3ccca511b052e15e3cae842eabd970069663cfb49e74343a538757b12c8ac687f5f4b148c40cead089b5c9cac796c723019eceb7ceabed197894f55fb6e71c950365e24a95ed174f55fcb52c8b1b64cf1a83b7260f8d282a23dde24fa52ee4bed2b056a6e36c9657a518a5b0ab8cada0419a0181b02bfca061c950d35dbafed59f7af87704782c73ccedabf2}
\pessHexLine{4cc6a431792fa07a7e908d0f2f2b35a71013147efc52f77a74fdfddfdd6abcc574df0fca8c07e34a5344f77e41669c7606d7dfff230872a3e60c29b83d337206d81745543857487a7d4ecf21d35330fe965ed4a29d5fac9e9f5f4036a2708e6527169ce73d0a17cde839ebc444296ca8ce69d1a37b6e764eb7dc03b6dca3d112d40ac42a653a5dd20b7ed3a77a63bf314251cda2dc6449c4a33ee00e44c9ab81}
\pessHexLine{ceccece4329a5569df4a75fdebdff31644f500731176f5db734c05f3175bac90a7425b136c32c09ac22b075ac64e614760ce2e6cb47d49ba51b4d2e32c4dec9baeda76631f2f72ab259b1878892d69788faebffb1dfe5bac90864adffd81ae303c5fb7044b79e5f163bd54dbcfda0eea53c880081b5ad0c412ea314436d1eaf506c572366b24899c3256f82d66e4b4f82c43b86eb1e4eb91b3ddb73740c49bee}
\pessHexLine{928f8351d7b60d558009ff5a16eec0c823a85ebd15419c0597912ae53630288d206615866f8e87219ebfccb49ce5e592078d762e4c0464daa0e33960f9c796a661b9094f4e8670c82a0e7bc4b4ecfeb2d1de92f7fa4fc55cd25435e1a7b42a15b24ebd9f37ed35ab6b7bf955fd6e22e8133261c453170de5458395bbeb3ef1c8dfc0b2ac75bebac1df2c9cb7a295b35661d887267d44878cf26c71d18d1d1225}
\pessHexLine{4b73fddbbf068eca461fdb209a0a3d815cad80e147ce56369d96d60d2eef9fd81a0733fff3cf8d635c56598f0b36fa15d2d8fba98f1cc81688ba91bf21936dcc62d305ac83012c02c4ce8551b6c0bcbea4269a5e7c29bf9226a3cb8bd6fb533adb84e0d31682cfda083edb0eed2010a3919173aa8b2a74ffda750661cda2d7d91dca34ade5f359c957b15d98cfbebd4d7b5ccfdee8852048e498e2540afd5696}
\pessHexLine{9d585ce36f9de94231bca9c390ec6a2fe73bf8765d8b1ea167ac734857dac8c50b2f6deabe9b5ad3aa11a21d2affbbc0e6e0e94ad0a7770d49eb14e3cc289323232f2ba9e325c203829e5a977ef54596d0252c1563eaac3ba5d3665993065dcad4a659dd4a9086d7bbddf6d5d0fe7de87af7535e60deb0e0acd7b57e1b0ac7dcb85f32e0de068a549648193074d7f3fc468dcbcfe5d89d028ed04d2b692052dd}
\pessHexLine{7d86ab9e5d105abc94a02434320629c269ed733def47bbcccb20324e2e138583ce6a17a794de0a6637edefa1f6c37782e333e5e151a56d9f3cb8af5f71c70cb80bac9d9acdefe26e95dc80c13523b313bb41e2abc9cdad3e284e113cc22c070efd064739339788866df3ab96a14fde85ce11117ea0e3d45cf07972877ec9a741f02d5452494ac582c4b804569a63648d993e0e9a382b923f75a69948949ef4f9}
\pessHexLine{8c1688f679ca353b50d9e0e097a06fcc712e04c999d2801b5a353ee0a5c24cc085451b104e7536762b7dc29418a93f4cb838daadb80df7edd35f7aff3e70e873d83cf42c42af9a8fefc29ac32eb0c67f58951c948ca6fd77c699973af747e403f8a369c3633ec59ed54bc2d816ff52aea0829fdea034426fc475679dffb1e0dac014491a4bdba9a271373a8a980fda115f2b44d298ec0342804f3bd2327e9f04}
\pessHexLine{423bfe50a51229d2fbba46c6b6128eaee6377fa370efce4f3ea9457e6901524b6095fac4aeb2f9299c16ea1bb9ba11f068b10b3eeeee7d8c5597f64567ed29aad21ad4b0f8f46c9de6e9cdadb5a9a76cdf5dfa39edf3d6236e94ddadcc23938d552a07d28eea595feab84f2d15df2b29745e8ceb91cd3e5cc57ab5f6cc73bf66f359c55470d8f3eaddfaaff1a98b43b85733be437bbb960df7fe2bbcf549a1ab}
\pessHexLine{ccd254150c36f6a5e164a9ebc3732b416ec2c3be8fbdc142aac914b5bbc8669250a1655a48d8b0ae35fe1012bdb708be4a3cf3e4ffd394f4b6a444c64bee6b60877d24e7a84edc33bab25453e2f3d6488c54ca0ef1526deb69c34d4db1857ee43cb62de36db2beb3bd7bb47f38782c191bdb0811063ee00c103bb4b902fc14d5d0f55a7135c263d1a852d74a4880e28a715393dd5d6c7dddda0ff89eb475973b}
\pessHexLine{93f62a3069cabab222376eada76d9d6ed92bc0391616294a6eaaa904a7291f6d79ab8129c0b732795a153461f16dddde9ecc3fb40c1ef3de0307176e7e3881c6a635177377fdff5cfba1e45a4e5a6fec70de40d6e9b0e9c67fc01d73f4f8e8696bbbdde2890085b13f5eacb2d0f6e47360bfcd88b4f9fed3fee4d37cb3f1e9c67fb349e00d3d6163d57d3f96341fa1fa3492a025b9ca98895f084b735271df76}
\pessHexLine{449218f62ed25cc24706d949249e67e498456556f2c502abf2805e35213b7de091fa80073cff0a83763579d040210c3bc79303a44c7ad51bb8cf52f775519acac5b4df4eb76b0cbce33e6f2eff0d6a75a162f177ab26165a9caf5f34ddf2c66591876b5b815abff9a77b3f6bed6e9217d6d4549ea0051c1497a68499daa36e511df6ba7738c73ce45bbc54f24d1f07159483f53b9a4731005258fbc3eed3573e}
\pessHexLine{8cbb9e5add0aaf74bc6d2fa1429431f4fe0ad912817b630c6279554cc1041041b539f6f7a83a555a18ae50ee62f218075689b3267e377df8fb17504b030414000000080000002100a75bf28661090000371a000026000000416e616c797369732f515241434d5072657061726564456967656e7374617465732e6c65616ed5594b8fdcc611bef3575410c0e608dc51a4a3a20db252567000c95e59b20558d012}
\pessHexLine{bd64cfb0d76473a649ce72851c84c43094531e409c536020c821f905b927ff647f49beea6e3e66862329462e91e55df6abba9e5f55b554b12a4d4d275ae4d795aae64f3f3f79f8e4ccc89530327d5866d2485d3f2a1ba3a409d4cee6474aab5a9e5cc85c09fd85568bd2144170fbe847c18fc9d1507a4975262917d82453f29448aaa5d4552d6a5905c1736c90ad486a5a8934c5aec6912226af44ae5e8b5a95}
\pessHexLine{9aaa66b5ca95ac2c45232b9536924481b9ba4965350f4e68dd88d4607742b9aa6a2a17b46a2e720cebabf2e842e1864c54a0503479ad06623d11bab8e689c0c875a3a0014a3261c09934737a9ea98a9aca1fb9505a986b5a99326d127b13cfe21a276b15d195aab340975482402e0912b9bb0cf830387b54e068de809c11ba6281e7c1d1ed20d0a290d54a2492ce4e9f3ddbb64810942b094d24f895d203b5fc}
\pessHexLine{6c25216f692ab7f0b411ba6e8a139667a112a7373fe9686c4d3d7df4bc5fb5aa3f6d65d28c779cb689acaa7e7aeb166fcc2752548d91051ca55b7996a945fd5099a451c31c5bfb89ac0dac7126c0f60ba5d3f2ead4d8d310bbd44959ac9a5a5c405b954cec7d415e26228727c0593454e25de394fde781aabf9409859aeed1cd377f9ae1173cb2be5e490afd9ac6e47140ddfcbc5c9cc2b01b0a3141e1dd733d}
\pessHexLine{9bd1cdf77f77bbb18ae9c80fea92078b46534cc73f23b3c8b70637dfff230836f070cb6eb8ee7878f9a9fc4a9a92d6af8220950be770bf504b282234d492a2cb81dd9b6f7eedf8530b327304438dcbb1e5a38fa8ed8797ec369abe7a52a6f3aa4e4fd2f4219c9242b0afe816dd3d1f11e44db49e111c50d29d205819b581da9942091321848a38b1a72ba7ad4ad6ee6cb87054e8e6db3ff664ee8135dabff9e6}
\pessHexLine{ed1fc0e4cddbb704375f909ad13146bf1be6f64ed84df78e115ea098e4a2aae09c390bae397c6c7423b6182e1c53f37e21c69a0d25a25f912c56f5355ba00216d9999ff376809200814c90cab06ab93657f4d2d362a9fdb64c44dd0d1cbae369cfecbc10ab18c110cb750c988840f21583da119d6e2447bc03146b579c039688a576e0516a39278470a7edc1f6b1663c9b708037df8d1c644d7e03a6a1d23bbd}
\pessHexLine{c61abd28f374440f73154316ddffa9d305bddcd1792c0096d79e7346d825fb01b42a5b2007604e006d9561e0521a514742a75436357f02a02a4a4a8d58bd686a0778418f840eeb44dd631fe60aba621fbd28ebcc9d0658112b79ac0e2cc4568478a015dadd2cb6d74998197c1aba4f77e9dcd2e2395e6eb7e69c6b8683db79ab024b97d2ee89ac4f5e1e5a9cd23b1cd9929df0f9d08cc2eb1685ed301c3c3b47}
\pessHexLine{34a52ed635e8ed84256f43a0eb51a0dbc8b681ecf7dac0fd0948656203f74a47e81666f8d2ac8473af8271244e48e838d12e3e2d9d3eae3dbffe9a4f7802f65e9a13b344b002e65e7b3440a885afc7a28613106f03cc1a523beb67334b9c1d53d04bcb4744d62163140caf7ca47fd28b693d28dc8a8c29f3408c3dbb38210d3114baef96ed384898d884efbc6aa4790e1cbf649d6b04b7434c0d4c444e88cc44}
\pessHexLine{59fb2a70a2c50c319677b8dab7bfefc1f5552f1766de6b255ebc7cb709f7a4ebbcf41d4e39d28095a5d4f935bd6436fd35c0b618fc39d6474069310f8e67a033fbd19213d94a8b1d5d62b33878c61a3a0390543e947b033ee602cce6593bffef3f53f7ed73326fe0948b0058287d0630c1069b9ee7d57551b8fce4a8de72c738354d120c06c8dde12a4eca0675c90e6fe11ef396cc3c977a09043b76379c036e}
\pessHexLine{3a2d7a7fd839061429af62147d133a31e5d288621fe046593f3cc40752900b4375c911b81f0b97f33bfce3ee6c66d3d8b4fc8e830f04dbf33da83d1f03ed84646beac91dff40bc6497daa71cd1be9eadb370666687f1439bc079ccde698b6857855c7ad7d97593e81d8a04857ffdd37721ce072d75ae483fdc3d7ffb9b03eee9a3f5832c1af4a58bad582d1bf6070f5952144e89a518f765d7bd918cff75d21b}
\pessHexLine{21053990deaa906c5ee08ad7ef005f286f15c57eec7486136e3b0af40d974e76e0aeb6721f109bd18c59db11e87f95d05d9cf19ff732a898c11f50316c711f5b654ed439a36041cc65ed10b1b6158e870e3474f1b95d82db4d8742cddc6a67749bc2cfa5c8e7d5da307b1665864073e908b31da163ee47af8449b9050cbf46dd62c629c3b981d2a8782be9fb3c34f835da5634468f9596c2b85850fa925bb58d}
\pessHexLine{74c936b3faf2072d6d7f23d720e3e9fdeb677dd9eef7c57e4f64494455565e6d919866cfcff65471affda285298bde87a74efa02c59f8ffb9cd7e57b9f4307ce233a53f38a13a93d1a91fdeefa06d73afb3be60bf7fb0c0d7fb71b6c45fc12c13591fb4003e13e5ea3858c02efb77d0b534b10ffb86f600a59586f468b8295da34161ef8cdc555fd5f8a5ca5dd9b0a2a7f057eba870a786583befac04b0bba8d}
\pessHexLine{bcbcb27d02fb69d7f3c0858f5cdf73559a9496b0ba259694c6c86a55e20a6ee0f6de78e6f68967fb8e8f2b2007409b16b95892aa28955c49615355736f084db3444cdfec7455fe2d247691c3668db560178c3b71b6d27d98f9d11a08fdb7715b311569ef4874f30d34d6da9fb70654d97b019bef2873ed5c313cb89753a2a7872401f116aafd25376ae8d2a1cb0498534093dc0b5fa09a492b1c40b668235610}
\pessHexLine{fbf7800ee3c4fa01bc393f9b96c25a2e16f550cdb6b672fa60f6665653f75ddf63d516e7f576283d28cb7cce52c4e83e516cb6a87865a252e7cd3b7e3d592bec436c8cff42e3af9bdbb220cec1bdb7797b60251a9e3ae04c0f4555c7af0b6408ec8e0e4def40f7107d432df8d83d7cdac72f0a0bda72cc0dbefcca501a75333e8c5e94e66bf71ab8a6625c3e73df30d458116d30ba79f357fb56f282c333f4b6}
\pessHexLine{7e0ef3e0a84d726df73af27fe7e6dc7afa37df4f45213daf7b95ff58df00cb3d9567eb29209834c4484f5b56ecec008d1f770fdba7c37bf6b0bafb7ab34f6aff74b05382d99e725481b9eacbd8eacb45a5e17b605ba0a9d5eafbb0d19b198a305dad9919ff4ef4c5643a88683b07748fe8fc62e488bb99232b4e20dd8b2ecb61ca5615fefdb12b3886e76eebaa94e452f08bb61175926d03bdbdb1ab0250b001}
\pessHexLine{1ad83df82d6375c8a27ada9ceeb528e3954254ce76773a23dfbcf96e8322a6442dc5cc77758135158589ff57108ea307ee91633523dd15f5931e72e8106d6674d4078115fd9157cb3b8ef07320cb17deb97dd7cafd97d9f96aa289da75feb505c36ccdc0e4caf4ee8e09a5b24e35bb05fe6e28db0481d429ff3ff5cf10ff01504b030414000000080000002100b0cd9c3af2090000001d000024000000416e61}
\pessHexLine{6c797369732f515241434d5072657061726564457865637574696f6e2e6c65616eb519db6edcc6f59d5f718a3e846baf5696ea1681631bb05cbb3624c7761c59468c0d31e20e97e3921cee0cb96ba92d10144590beb505da3ef5adffd0f7f64ff4253d672ebcee2a76935a1644ce9cfb7d86222fa5aae041c1b20b2df4ece5170f1e3e7ba178c9145f3c5d709605c282bc78f4ead5ec97bcd0fc41b6944a5469}
\pessHexLine{7ec23641b0bff793e0a7f08c335d230af0f73cae2b210b9009542987d211db4b585c49059ae565c655107c899b5ad62ae62034c492962ba470ce13a938289e643c264a7be74ce33ae18944c48cd66640e8b9e31a28aec5a2e690b10d22564c14da30cf85d6a2584292b125e44c6b601a122632c4b224741dc75c1b68e49a070c5fcbca62eb554d92a36c2957bca8f6b832fce05cd6c50235936b92f7c20057ec}
\pessHexLine{3c23a9635c5417412c545c8b6a16eced0741c172ae4b869a1a2bf68c1c04b2e405e818ff2ce0482c9f97c8062da5edc6cb9a15559d3fe86aef172d8dded2ab8a55fc19af9488fdd2a3f7a4e123ef184bd678f248b887ae4be1054309ce44b1909b272c5b738d0ac8821c545b25b5f54b10ac991266e5372bb803577ff8ebefe0ede7fc2bae24ace69ddd53780d6708f1e545c911e4b1282a7c82d379fbfcbaf3}
\pessHexLine{7c360f02e70f60e75a6675c5a34a468a67a8eb1a09be19137b3387b086356e1813c09b098425bebd81ab6fff024752669300f05fc8b30c8eadb80892d2eb1db80d577ffc27e0332dd1ee2db80bc7e6458b4b8e0bc706e210be365096546ae2ea0e1cc03e8407879fc20d082de97f4c26063e67ead77cf18c22af84b547e34a2194894794790f370c7078b0ff8bdb0eddf1813b06e5ea9bbfadb9491f078f0b06}
\pessHexLine{e50bccd0995e617e860356281211bb87f189245859661710ea5594f148afae7eff0d84855479849e2df81222541503b9945aa08545753199ccf21211d506de5ad69181d7ab292cc43a2ae566eab94743011aaa48778e4452864e4b8f3f41dd1afb588d0f7bea5a71b18660a98872b98862a62bb02e68c868a232b21499fee787b70f3fdde28403a21bb32c36b68c76d8ba4fe170e80723d93296c5523932f7a0}
\pessHexLine{053fd8ffd95655c87c57dffe09742a377d9e373096ee81c14338eb8b3a9f425e6764dcf967a0b0727524dec58c9c6cc0c0e0a27fe98f4c9c13702141e72049daa23fb8854fb2e0c6e59ef364f096da64e8ae7584899c7e7eaff14e41deb9e5a5bb0b639f38cc36d41adc84b642948d024c240945695a50202a747b03a6088c401c64abaa12cb14e3c5646557f29e4c243ebae16b382485066161f4a2fcecac99}
\pessHexLine{ecde165b049a34c1106ead022e0f919b8f88be572d43457d740f1e54a6955835b0d39459adb133b08c4f9b26d4b4184029b12060efd439c380e385ac972960f3a4e2e9db25f614d771a19288cbe2d4764656d43a56a2ac3ec166c78b3dacf93191f70dd1f4b81960fbf2a5d877f2081bdf393b1719fa0eeb3d06525ee21356f090a1daa7a6e07ef54c2e604501844baffb4b47ce38b61a6e9a927d46f576e32b}
\pessHexLine{e386d20357da921e623b4a6005fff93b8212ecdac3ae0d6c5bdfafabeeae9ebbbe318b995a9080e3e2deadd26bacba82c6a1a705764160700e9b9d45dbe1bfc4d59581e9f13ac5f8e83327a94e5f0f653a1da3bef6a48f5c873a22d4c714deb6c9bf503211199f71f3e6571fe39425b89a615da80446454c8e0bb1a19f8b82062b38a7606eb3e3c8b3f9554d54eec09133cf8d1f8d8f6f6c98348ef13e1cdc22}
\pessHexLine{36ae9461a62bb6e48b476b0acad0b484e775e58d7f441dcee6b99bfd1c602cb34c681a880c3b470d19f9e87dc84a0807569d347d124750eb675a19330d4731e07010b0de85b46e2a97a3dc9b170671b8637830aa7ac18c52e625a2f528931b4c6fcb6c039841187a14501826181cd68b8d0c8fb1f0bae8f9e1be74568361cb0e6dbf6bfb80f3c38f16a658483351309a5927bdde63877ceb8d7bb6f33b11eb22}
\pessHexLine{91d9c2ef75dc6476d586c15b7f0889884a3bb8d4866edf178e8cef0fb73b8c0cd2133373787ac64d7589359614e2090ef282c2d5f86cd25b8b4ce1b5fafa4c843e449c89b2454da5d4dc5446b29089b6ef5356e3998e812c70247c9baee7509b43d293a095dd953d87ef6adfae82b7d3c83660af37b5e962646b03d636194ef91cf96ed423f801794fc190d6b6c474018d27ccb43b2cc1ddf78872c466ab2561}
\pessHexLine{93ade111a5cedcdb138e52cc95d0adc797b13264c49144a6798dc532fdcb95922793ce21cc7bab699767981d8f89fccaf6cb13d7178360c113706639e366da08a9d7f90e6d9c6b0b4dbf0e3b0edb1c90d4055470ef3e2c788cc241882fa068003a694f733d9efe9430606dbac0403ac7f70454136b2ed206705d699b98a221d1f3427b6a5ecd74dd1c7d48f08826b8fbb0fd04333c190541a9c49a2cecd5d29c}
\pessHexLine{ae2a30689d34da1e861ab5da23686f9c19f8c775c4abeffe0c6a0a2231e2a0c6c8a5e8d69f0f36fc1ae34a73b83581e680b08b0a6d1082b76e9c218c884dfc3b4bb7b86d3f232d7adef3e56a20bd51ead228f561c2c3a5416cdaf743532edecf68a27fb5222b5e4e1aed865a1a662855d7be238386ff4f593a1511fb21c683e37cf7b3fba6f806b60647743c242bcedd49bb139d5820f3797372ef6de0111454}
\pessHexLine{42aec1e2a024ca178df1391ecbb1aa635db89c1de0cf2111fbf7bf9c3c299ac764f1a591c92de6aed17994465e78db35d51452fc9f3b82560685a99216bc692f438ccff94c5fe439c1383c63871d95815b8fec4aa26b336567e51886c98796369b1b271f57793e2e41da3195747a8711fc9d77b962c592c3c9f47fa9000d59ea8208d4d5f19d399a9e8cac728d043fbc245d2f5023cb7ec7da1f994174d9d2c9}
\pessHexLine{022cfd53d892550deea874cf77c5a4b6f7082ee87645d9843465c542e6d8a617affae38bd1b355cdc608bd6e8bfe8666683b149ab352356fc75d3ac5f6edbe225a74c23ea3073a4ef75151367b63d9d816f7f9fb0a2e77e4ad37951f16054d324809d31f7f7b313f1dabed07cbd4dd6e989b779c6ced6146bb9b7af3d1c08efbc84214f60aa4bdd037771034b0d87b0cbaa10ed366d419ccfb741e3e71c79b13}
\pessHexLine{9a260cf8f3d25c91872e0b27b0a1bb14d46d63dd27c92239abe2141f37d8358c397e0b055d92a1f10e7002fe1ebf3b0c2d73149e70ae01dcf4c61f390af56d32f89a65ba81aecf1d36dd8db92d8ae651c4cedda61d84461ef2178134ff789be2d3c9481b87bf6d7c23dc8e56264d9abb4f3fbe52ee49e3057fb16942a2fb1107a4f9f0418ec229bbc2d8215314fe0b92dd711f87284412a17415283a2d4d6d41}
\pessHexLine{623d50d41544a531a2304cb1ae606499db2f35bad88a71854a40ef0b131e64b34cd34ddebbf63aa9f76580d6dfe14bf766e1b8694e61d823f750621d7c3799195ef0b4d09846e62bcacca1c34d5f803f10cfe9e5be237919db6b1c47ce5e33b4df098e9b7023ff740c66159e7a7b45a3ad79a764a1e237312d6e52a77057433d33b810c0f859b2eec52ddaa5c51c896caf980684ba97c6c32f0374fbe2ae01bc}
\pessHexLine{2e06cf1ea2113b3dc67ace8b05fd6efbf8f65f504b0304140000000800000021009a9a372484060000d914000024000000416e616c797369732f515241434d5072657061726564466163746f724d75782e6c65616ed558dd6edb3614bed7539c5e4d6a1cd57293a64beb0269daa205da2e4d861568901a94445bcc24529664cbceb6bba1c0ee8601c35ea0efb0fbed4df2243b8794fc273bc9866cc0121890c8}
\pessHexLine{431e9eeffb78782891a42a2be040b2789a8bdc7d777c70f8e628e329cb7878a878bf2f02c16571200731b7ac7bdb77e02d2bc49843ce631e144249507d28220e7cc2820232466d2cdeeee39bcaa0545998633f2ba0cf79489656a0125f487c09e60e80c9107fe8055b9354c43c7361fb9e2559c2f394051c8e9e9f9c2cafcfb254ca25bc4717079928a284172238cad4206309bc1b31598c92837800c7ac7c3b}
\pessHexLine{4a7826027a24f3d7aac4573980f74286aa3c6469cac3233156856549256905a382f93185a983b4ac9c173d95ea80133679c95956f89c153978bb6dfab3ac341363567008791fc2407b6404813d847db8fcf15707ec98f7112231880a6c7a2df2c2b453f767d8ef5a0076671f9f9d8f64e9c65c0e8ae86edda607568ddb4362631bbe8e6a2a10cf88c5fd2f10ed52412e0684b0ac5791032206c9282e441af309}
\pessHexLine{31a1061cd9408a103a8b180c714108ca48e411f63f3b9c8fd6ec90090295290c94e24c477e8c90865caa444832d38c51f869c5d00b2d8237a309d8250c21bd1e889abe12f6c07b683071f382a760bb819268d876e0f1f70bad7c386231ecc0de4abbb1b69f8ae21b1eb8aaff0a455682bdc8cc10e6eb709c6bc6a3ee697c6789869b8f3a6229cf8cdc0c2ab9eb0b944fda98c2d009bbd086cea62e0feeafef7a}
\pessHexLine{085f82d7d9d487986e1ce7b5c1f3d662fb0076ebf650490e3dcb1a33d400ed8fef2a71ff00a76ff9079e29189e1965be92b887487619a58b7ea612ad201267b5c343a892046a2a1c05646c6426b2998965d647dad252172107c40d7c1e2b3940ad2b3dab42525083318e4349533ec9ab519b14a99747b2bc5694f605bebec4ad054352e80b2111c7cb4fbf802119e9d52a8d7901137cd429ef192e87c83502bb}
\pessHexLine{703b95c1b46160fc198b3ba72b6a9db85eabd1d4596d9a36ada668851302ac0811fdb86316b77ca562ce24e54292e782380f117804ca0d22a5728e00ad46e3acb499dd43333bc6e5f2dc17ae8782584bc1311f20c81c7393417547a34a4f7ae7231cde4ecbdb6d790f5ade1e4e8244ab8c27cd897a81ca3252f1229db51ecbb39b316b47dfe25b05d0e3cec712c9d6f1d8fd918473e83e01bb99d74c5a5b4823}
\pessHexLine{2ec7e16b2c8ddeca2563b870b40758633f07e71c1344b7b69bade544277802d9e57860e1b6401e839513db385d76a9e74374fd69a549769d68fd2b454b1628961c4f6234bb1d25e1b411c3ac112b0c0addc353d4146d3e7b595cbee3e221f63af79f41bbeb9ba8206039cf71d18f1f3dc17c91a470ba30a86554e1a62a4765d47e2e4828fb8db45d8901ba5d3a75ba78d405947f6c6cefb6e72002c68fa50bbf}
\pessHexLine{6afc4a4fdbe9f6f4c8ac84d36326bf3de6811af36c4a6bacce4017cfd41e1f420fff519b368686ab16587d8962ea9ce9e13a3e25e3299c7e78a342f286437a14cf2c385c1c162113ca3d9b709cd012979ba64eb70e77d29d2e05abf19d687ccdf3f46aacf1c898431dd16eaf933aa2b246173a97acd386e998a13a979d5e17d99fcc2726e89695af75851b884f0a38a747217b26007afbe3f7198da2bf0ad095}
\pessHexLine{ca5810211d46b2daab37ae3c2a7b1ee32e69ba3641aefa589d9db99e9960a5dd77bd79f680f5592363e5d152fa69e0e6b8199fc91537658b7eb5c830e34f2b1c239341bb6ddd8c881a4d341cb4a2d6021aadc6aaceeaf1665a8ed3565c93d0eccdb346798b37a76bb1967ff608b27eecdc2ad1d0be1dea3a1ba8ebdc0a7522b965eafeb7745d53cb2f92f9b70af8eb58ba114d0bf7287ddd5b22ed5f21cc4c7f}
\pessHexLine{f9e967a428a2937605907d2a92f45a30d72e77d1399b8ef288d65218aa964ad01ec671885db7ac8c75aa581144a3fa6c1e6dd5b69cb1b69633d2dafcbcf7baf5a0fa0cd582aa726e7b4e161db66b89aa6758382aa3c5327c1d494b9f141a15e257a342dfb0b0e8ad6f30e7b34afacfdff44359df58b0a2ae9baa0f0d57559c78a138474d9aba5dea0f3e47d75ce96f506e6bbfcb5f6bccc724d7b8b8517d3d2f}
\pessHexLine{c90595c11b51410af17cc7522ac4a09f0f4762ece6d32401e138f39bc486d07a7c8c1574fe0f2234abdb84d8bacb023a3a5479e1060cb579f9d367bcbddfb5cbbb7b5bded6cede7d7cdcf29c8f1d67ebe1dd72568399428a5eaf40d304d1f3d5082fd5ff15b28b45de8d6e4bf4a121ef7a1e05835bdb32bb28cacf00f36e84afe6b362e416199339d5745407d3b73ba491cb907eeb3e0dfe05504b0304140000}
\pessHexLine{00080000002100458516e475090000f31c00002f000000416e616c797369732f515241434d5072657061726564466f72776172644e6f726d616c697a6174696f6e2e6c65616eb559cd6edcc811bef3292ac821a44c8d57dac0076db4816dc8d8056caf6dd996bd863ce8217b862d91dd9c66734633c6028b2408925b12203f97602f7b489e236fa227495537c9216748590e36c0ae86fd53d5f5fb55755b64b9}
\pessHexLine{d206ee4b96ae0a518c9ebfb8fff0c933cd73a679fc48e925d3f1692a22ee899b763e65462cf84b6558ea7977f77fe6fd1c9e2a9db154ac39988443a412aeb93450a852471c988c81e539c71f610a7884b3826b2822cd4c9478de098b123022e3fb6bae157031e3b230cc701005e44ce099b01426414620e4058fe87c505acc040a08299bf074e4bdc4935361b8c629fc53949ac352e99898945218a657219247}
\pessHexLine{69190b390325adac532652646f7940c40a5e10272459099ec6053030a468ad8a15835f19cd6af161aab4e59457e681826579caf5c8dbbfeb799265bcc819923e3b393ded1ad2f3141a0519e14f0c0fc4ec9b1c05374a176ee179c9a429b3fbc84e4c45846657cda4e3d1997afee865fdf9158b5986deacc70f53cee443a1a352980eefd3444c4db5d0cc91e99f70a34504cf188a742664ac9627954d5b532f78}
\pessHexLine{a4165cafda73a79ce928a9cff2a49291caf2d2b049caa120df29e979a98ad0a882dc2cd136b28e9f3a0c1f08f39a47e04b3882ebdffd35c09f47429a55cec1afd6244e1e7b50cf8fd4f4645e8a05f83801fee17b190470fdc3bfdc6e5cc5e9b01a1845836929610cc75f829ea69dc1f50ffff6bc05d3c2cafc61ee64f80ede3de5df5280cecf3d2fd76241118a9e579a672e80787cd2c46e31ce5851809fc184}
\pessHexLine{82be52c34f88db1caefff8231cc27bbb86b3254e5ab383ffed1315c31c653f42dd001c935dee50f12d0338769b90c7314c5648957203c8698d4c1d37f8cfdfab2f6b48977f674a5fbac89cd7cc9081efaf4787e16741a87921e2923fc5f8758bebd14180cc1386b987e18e7c4a69bd39fabac949dec800e85c83b6623081c48ef9158b0c3cd32a1e610281df3a60bcc96a7b141ac98f949ce9fb7ae6280ac48e}
\pessHexLine{24082c23682dfae4b7f58d4aa14f5174141e1954c6297fb16def8e858ec17145ca926861cf6192fd46f334562817c8e706dfa06b7836e1b13b8adb731bfb44297a0db33ab5233c91acb2b6036d810825b07083418cff5d852b8ccb7042c1497b0ac46804b17405ef762508292b0a6e4645998d117a5384be67625464655a0fed379f8ff1276c49195626aeb38a18e4e881318d7063884a84562e34754c802a8c}
\pessHexLine{60e94b44efd0b92abb1ca13b4f3049888f3dad2d8d751d65592b48348ced68b21a3bcd93251a7682e6db89420dbffae2cbd646831b57b8f133775a9a8e678aa58533cfbb64192626442d118332f0d9d1f12ec3a0b3ee7f56670d4248160401a9a197c8aa5cb4ede4b29b3281369472aad2d8e661b5bdd77eb4f54683b4cd11254cce3040affff067b86a523984878acacbd58830f3744ed8a19b00d570151020}
\pessHexLine{107d2b40ba24cee5d7bfff532d0545024ae25c5f246af9f143bbc71dc054abccc9e00ca34320ae4aa2ce2d283d43962fd110df350682b31e30251663aa2ce322475cb025113ebcdd257e7bdec14eff815229a5f2db80fe9e755194d291f4ba4002da18da1145da5958e12ce5fdcae5bdef5f84ab205c064193b39fe0e5c1453c6303304e0e2b301dda1267d7c9fe9a64b1e1e890b42f84c095315bc83aeb59e6}
\pessHexLine{79b575a7aec47e235fb85ca80a95847ca84ac96e89fa8aa55307995b16f6b7590331ed2b51649f3e2f87fdbe2f6f99391736f26fb171d94e31273bf58cbc2a238f6d3be8d78d2ca1db03020b5427006915f6f37282bdf26387bdce32f34112175a579bd0bab2a1d5242bd9e3956b5247d602d84d165c2f3842ecee4188db7816f939c1dc1c6a3ddc3aa6179b4c345f40dde1577d6bdbe1e8960af3d0dbfd2aa0}
\pessHexLine{b7ebc6cbf3623eadc3e8315ba9d274b959036da2c4df3a99b6dae0c100fb2d3449db53c287cce9d21b96b48887613fe7f2c9f52f58ec43f77b1862b9b6c5bffa380cdcd761604361b14367a91c45c5a2627360a98838706dc4d460dbb2a893b9ee1dc9976296f4afb5ed565f02ba89f7912cdb591a346dd51cf7272422cd3fb6fc87f34e3c2aed9527fa22e5a797b06eb5c414ac8fa89853259094296beb12b2}
\pessHexLine{3cf0b4e058e6778a4544779b71ba1b861f13d5123efa0403c171d51cf5d888967dbca699c71818d81ea6d3fa9a5b6e0a48abc9eb6bf11015a8c57383956df5c225fe712d5f055637494dc0e2fb5754b72601014c0b5d7ae91048ceeb56e1ddae56215ddd6df538df291f75fcfef4d5a3c98c9b8a07b52ffd858ca85082725329fd2da83a3b3a46ecf1e747c7f3c0024a5d24f3fa3e81e1b85d810732698d6830}
\pessHexLine{681aaeb5d2ff47dbc0fea7862241ee8ff52deae0eea195eb9fc17bff700f71756fc8d2ed1c3b6fae3fb693b9bd715dd91c34f09085f76f0af9c03aa07674321da57c6434933dbd48e58d3a3c02077715ef61bc5b36de390b368e1aac683d98d642b425415c83641d04ebcad093555d415aa1d1a702112e9bd459360e6d5f3a5dd6d386b04f8470e80e68dbabb130bc050abb61d8a3c1ad027d20a0fb70604899}
\pessHexLine{3e20bb852e2a13a6f5c6d3bea260ab7093aa4539d9d67471b3ae43694be1be205587cc309cf28bbe32b3b928a33c9bf24a77e841d04f866e6406af717296f2f1449532860f6f762f646ff04236834b7bc772eabfe9ba77860a5c0415feed81bf99bd0ce04eb5e9d26edad44d073792c6b1284c2308f80bbc226052cf82e6f372f3791174afc196162ffb8438ee02ec3692ffce81217ec8e630fb1896abe518d5}
\pessHexLine{753f5373fd9befd1cd488c1ca4e4b3e6a04a2b9418853cac70b3e26df71773c79fee8d3215122fc458f59d5409466c316f585e7fffb786ebfe658043e4dd9abcdcbfa0c9c0ddd6bb873892706796683af7f057f07ad777af5a21fffa86826fd458c49ca514f23c4dff97d2e64a4142cbcdd5fc00f7339c78859ef94bf318e74f70ea7577aa8d841527c4f69ad740e9432b5aa9bf963996297a965cba30c43278}
\pessHexLine{ef974d1d4485ee1c7eb4f6fa9fef353b7b380f40729b6ab95d8ab76438083acfb9398d1af2ce33ecedce76e5e023fdebae8136cf959d07ca0dacac077065c36aa0b8f48174e1fe4d0371395937ef6eee3d854f85e40e2eb671683c583486bba07150b509bf1eb7da9c7e680f87aadba613b237bddee6af6e379a57c4e6612c744f6dd878a1e9eed5ae45d342ec4c989f7f012ae333165a20a257bbd60b5dab79}
\pessHexLine{bb47d9430184b40e9ecacce1cd06ce0ca7ead417eb48dc1b7e7b6eba1d03a4813ddd5212a1db7be7808e6ec95a9451b4b14e056d471820fd0957073bd216c288853036eeb77012a3026d1a3a65c29a2d02159731fddff72f6cff05504b030414000000080000002100a12af109f2070000e016000027000000416e616c797369732f515241434d5072657061726564466f7277617264536c6963652e6c65616e}
\pessHexLine{cd58cb8edcc615ddf32b6e90454883d3926669670c488a042f245b9a113290851651cdae6e96c257b3c8eee93602284610d8bb6491641538080224f98220c8cef993fe929c5b556493fd90acc926403fc87adc3af759a74a656551d5743f17e95a2b3d7a7e79ffe1d367952c4525a78fd45ce6ba16b5d49e77e7ec47de8fe96191c84ae635cd8a6a25aa293d2e9a4ac98aca4ac64aab22277c444e1823f2792a}
\pessHexLine{a7640478de7dd28a1ba8924b596935c1635d895c435246ab02b2445c6b9e5e273c4aab69c3ff73a56b598de845223d5955454593a2c921b7c934e945c348c9746032449be9ba9431d6c5e0564048ba2055e33d132ad79e19253249ab440e9754ba877ea5eac4f426229d41b12986c5bccc9a523191a91e7967773c2f87245d8a58d2b347575743337a5e5162091de36f4a0fd4fc8b52568c4ddb8ee78dc8eb26}
\pessHexLine{bb9f95a99aa958d46c45d768650c9a9e3f7ed13e7e26a62283170672ae1235ab1faa2a6ea06ddbc63e782aeb4ac5f44c60f96b954f8bd5a34ae8a692fda64ba71d542af2b8c8caa616ec2a0d7b0284e7a5452c52521c1739d475717095aa583e50f5cf654c7e4e1fd3f6d7bf0ff0f758e5f5ba94e4bbbe1c8d171eb5eda362f668d1a825f96820fffc751e04b4fdeeef76347ad11cba97bae09759935344179f}
\pessHexLine{52354b072fdbeffee1794b512903f7ab85c5f04b7af5b9fc5256052dc69e57566a0943d054ce5ae03f53b319473454f1339a2844a003ef2ff1640c47fe974f8b292d8260d7e2e2febaa87e61fdbe203bdd29080f6be9063de14071dde49bb0192457dbb50ce88ce2548afcb1cbaeb663071da1582084c9498974d6a407c863f3f4f5291d008fe8340c4cdfbefd0ba3b920fbf80ec8d096266b48d42a2b91bce9}
\pessHexLine{9a5e1d0e0fd9e15ad623861b2173437aa6ec8b28cb748de4e467b988f0179219849ff1a1dec63cb7d7fa98750ff53dea834e53449dbca9693354ba3f071a88d269409814c508064dc90ab836a373ac73977efac9a7bd9edaf4dcdbf519b446fc2b2e4188334855b9aa95485fa84c8690866fbd67c823169b76117e7bb31d26cb49db9d1cba336093cf8a747a38125dd5aa0b1f837667c9b0e77a172eba998c79}
\pessHexLine{633ae3bd61b815a0da8a1486edcab7e602f5130d13a2a241a8d62342e1eec2caed6b91031575fb59c463b9a6959dc5122e2e0bda7efb573aa7d75cd3de613a3bfd48b56997646f3e60036189003fb0254bf6efdd39372bfe2978ed9f7f84ae8facac9d1d13b1c4be9461d45d3365d7dd665b934528e3b99c73d052658be54354f554de8c726cbc578b760054a88241b46e20d8894450a2ebfb7fba25595bd3d8}
\pessHexLine{41314162f3a272af76681f8dd9ff237c800b2601a2cd7b106d6046df4dcf641635b972304d3227d8a4e5de6cab48df1ea2a6c4cde0f04a36e37e93bc01edd8478042b4c1a63142faf9c08b3d54e97596411dff38d628b0a0acd212f6f9108f1f98d2e05c22cc936245fedd23c175619b4de29a0cc464532fc2fd840f8955e9aa9113ce0564632b2d778f7bf586cd36b6ee4e654dae3e303eff528a74a417608c}
\pessHexLine{be356ee042d46e29180d0fd53c34defeeadfdfffcb42eb598685edf92b862e7b81dda2dcb37531e3f54332284c0190e92c3270926cdc5f851908cad1b77fdeb32b5807a840eb7a53316106f7cada0b98664c0d872ac48cd8e93db94d9b1146cb0bba7780987b7b854be5cbedd76f61ea988bf792773764173c93a2192b8ff78266d995d1d68eceabf48a1bdaba67e443cbfef4d258fd6419e358c317a50b1f23}
\pessHexLine{3c69bc5e126ddffe61098a87caf921b58a0505986ad22d326955f6319d33a8b25871d2dbbf59cd9afbecd15dee30faf32e362d8ec80cd18b90b6bff9ad9161b4fe5cd4c6f5a0a619343ab7b95cdad9a8f9b173c66dcaee859bdbcd5fb635f7836d32080c57ad0a04409a68c3575d0a1ea46a2f7e9278ece647cebc361c4c98390b8c3fa139e4ceab3ef5bd4620bd00b906f76de9f735f6c91ee9fd22bf74679d}
\pessHexLine{c1bed6eceacc677cda59d07ffe48d7dd4ee6bafc07459172cf110a7cca28819564a9b12dfcb0c221473e35dfacef97cd04bbf8134b0f2c9ad34bda0de686d769009ac9d5bdf02608c1bf02a864c896354a9fb9fd9f586640406fa561abe03e1bb401c66448d3572f0f23e5e578a06da7d2cb60a8b22d832857db6f7e476f30810786e68d59ee75d8260e20ae5b886fc27510ae82609f09f25047feda83215397}
\pessHexLine{b22aa611bf8ddfd58935589eb59dc56100f3a23d38fb2c0178368c2560e19604f45893492a3e56923d631a9a32e8c7c660a8677723c28249c4715389786df616051b4f152a708d6da62e0c0f5d25457aec3261d5c6ca8096eee76b64c9edfbd8e87bc27550d27611cf429bbd13e85eafe155ae2a9d24a84de7dedd8e68022e1c445f331e1ea05a9a670f88dc69f7e79ed52d75f4da7dfc0d453f60d4ca8c72db}
\pessHexLine{9c55fd030bcfff587ade705272a4d1594b5c6f91de3b29ad0b4e3ae0f844e78f434dc076a10cc778b2d825c3fb4e441c0f08bd136b75a7b25618a855a5347888b910e03b36ce86a25273958b94af0fcd5d196978c51cd43845ce564a4bafbd6aecdd16f2a96e8289489c1a5633a9648e8d38f755a28e138e0a994f2110f4c050f9c169ef5884b3197e50d1b7c66f6b1e06dee0d11173f2d7ed8bcfd978d4b718}
\pessHexLine{35e1d9dd95986f6ad4b13b8afdec6413fbfe0dd7d149c0a6ee488b9ad1c49c23b6dffc8d2b2e9e6abed94cd5ac7e02da650cdaded6f67c4532d5b2479377e73fc638397257c11aae8fdc531cc51dd2f062e4d465c604df75d807193ac55a05da9b227ebf54f3a4ee6e3ce068fe1ebb7afd2f504b0304140000000800000021006b20c33052080000cc1b000020000000416e616c797369732f515241434d5072}
\pessHexLine{657061726564496465616c2e6c65616eed59cd6e1cc711becf5354e08367e4d14a247c081cc9802890b601d3164591044c2c06bd333dbb63cecf6e4fcf2e779d00861018c92d0910f8944b9077c83d7e133e49aaaa7b7e77452de12440001fc4eda9aeaeaeaaaefaaaba9564f3426978918b745d26e5e8ecf58b97a7af949c0b25a3f3a252a1749c278f7fe57c0035f5712c425d2898ab622226499ae835c4f8}
\pessHexLine{ad6712e42dce415a8808441ec1090a48a482622e95d04991978ef302c222d7aa4853194124c32242864cac61269612f222df485520cf4c2a996bc08565a550b252851ac19b7a13c76a417b49e5432a263205254ba97d48f2a554a56cf6d74ae425ea98f9acd667aac0795055eea011a12c4b56bed4424b1c098d7f92b2510e37aa449aaed162f64039721e3f719c5c64b29c8b50c2abe3f3f3bee71c074dcea1}
\pessHexLine{0cf12782a364fa357ba050a59938ab44aeabec45364f933809d93735d1c8e8918e6f49c9e35b19565df2e72212995051fd7d4e069c4aad92d06cf34ae0b657491e15abcf45ba946597f21acd4337acbbb4732954387b99a8b04a349a58e46191cd2b2d2629fa4786b4bbe32c854a98f2dd023e81bbdffff57770fd95fc86ce6d31eecc5ec0255c21c79bf55c22cb49926b1cc1c5b81d5f76c65763c789640c49}
\pessHexLine{2445fa458edb822b70f905dcfdf017f8e6b48860e1813b41d2659fb442121b0f575e3374d1e41816f0d38f4c7dee005ac09ec5b9b8ca6103cf3f8589c4b890206002eec68f455a4acf8395e36044e044869128633ca204833108d364beaf4e47ec9abfe1688323a30baa815a00bc44a7a6f2769463489e2fc0edecc19a1cc1c683bb3ffe030ee0097c8cbac3648d0bab3c2ed2a8ab11d9842144bffffaa7cd3e}
\pessHexLine{5232b0920333415f415e65c6bfccf675a51fe0e0d698e56effd696d9a9ab44cf4e5231c5e9daf721db4c935bd67a3d5a3029aa3cc2b469e66645514ade0d491e2c1d4cdb646992d51c129b14584878b04dfdf0613bba3e3227e276c292282b0f9e336b37ac32c9687576f206b588b554af0990ac251856cd5162fcc95b0d1b1caa155c77b6f31b4f21a825b1fe52c63a10f379ba1e233383e4ac4c13849d4f4c}
\pessHexLine{186b0a63649079c42edfa1a8abfdcde81015788e2ae008eebeff7b37f26bad1abd347f84a244c89869dc49e3a267bff914ca249bc375bb9bdfc956bf71846f85fbb8d887ac4a03b4291b5b638dfaf415ce443e45b7758fff224fb440547a6098b0c2c350f146baf832c911d48e1755b2a493deb61eddb2191da06b02ab5f26e641894a773434eb1ec1bde76bc4b022efe77b64643a36d41a2741807a6cc5b792}
\pessHexLine{3195c35006587e92a8920f0d72e39e5ea0bb33facc0456bf155a7f80142c26374833ab59d05151a4754ed0ac8c4e69816bd5385ed2e9d004aede2767daa4b9fbc39fe15bdc8c76f0f9abdd1aa32a66a9484317e476c93670deef67d7fdd6bff17cad2ac27489d00e4f9b58a793ee5a119415b6075d20a1f3e7c403ac502876841c7846f9145b8738c5c984fa183422d88ff186196d5265ec7bb67085608913bf}
\pessHexLine{05ae3e94cd94654c21d591c0f673ea1539ee72dde659a265404cfec03501c6137af5873fd52a517ca15a631645b697b362052ef99dead395bfe55b8c4f468c03885591c16c6532b9c83175db227ffd1512b239f68097b67c87d8da2525b5297bc6a86aceddb3f1602a06f65f183fe01e7229343d90ede8c81c9d60e50ba9fb4458c82698e691a90fca6bab3707601023520569b192eabf9337b333a42c584ddb}
\pessHexLine{cc8c42eacb2e30cd7b844b2b707671892b06bc5bcb2f493469f2149e3510373b21e037de78a58a3849e548f2574dddc3475e5dfb68cf46f2671549c1236032e1dd7f6a9f1a42a89f710f0e7f4da2fba6368cb8b54df70edec45cd8f603983ac14da9a43269562f6886cef68a065714da3d14e3621ab4f08779c8c8b15d1d376d3ef620a42970988edb886d345e6122115f279bdb1cae5d42f831c13c682b3e5e}
\pessHexLine{3dd0ef355e925bdd01643a3f1b21fbd8dc45e3a1d0a1a001d2b60e232b03aea98d1a6d2f53973e7b5ba339ceaaba0e1ba38d67cc980172e03d97ef7c9ce25699c01b1df8b0937eb8859374db34beeb6377a9cd14d0df4044d1b829d58c26ac29c9c5dca76c3e02cc54cc4d93446d0527449c9bf439b579422874c1114f1723ef9d1723d7deaebabd2afdbc35f0e8bec6d01f950bbcbe1bc6b71e6597fb312657}
\pessHexLine{3be51e3ec2737ec41676a856364ac44c74074064673e1aa291d7d3c2bbaf4db126ff02b7ef86dbff65b3354ce0ed88a4805c40132a031558d781bdb2eb936d837b6dd6fd5868204e807bd3eb04de075d8c060dec34b6bed3368c8efd2d20fc6b60ec7d08c6bdde09968f1a6ea340d0d38eae22b90324507863f5e4a156331eb646773adafbf4349b6dfa77c66d1467e1ba01f2bef4c1edb0367e1b68b5c7171b}
\pessHexLine{8be29bdd9eb26f56a8e7c816007b2ccd05d016ecc1256e44d7337e23bce9178261f1c4a221f0df6437e473e75cca34de0bfcfd4e32f83b5aea0776ffb6f16f2fd4dbcdfb78d8c3366d7530a3ebed2fc0faee3ef6645e9476b79f2b7f071c3fa4177d0287bb1bda3ea6bbed9dc958f57fdaead655bf85f71af918f71ec04af25304a629a9d43d124b0f89be7f556b7c14725c50b4ec9010e4459ecb2927aa613f}
\pessHexLine{fb70774260fff6d38f14d7ec30f68f68118858c8c0680c5599e45394d348a4155fd0499e5385c0e86bf39adffc03a18314215c9b349fb20e1cd1b508c9d13d90624d3fcea59aae03e29836abea57b6a775b23ce3065fddd3e0df5727a778c106a1598fc6ac0f4923379541942c83248eefde7ecf0cde082367d6b065c446b8899cfc98105b9f2321d6246616b61a87f4e2d6c91913b54db0deaf653ff986a2fa}
\pessHexLine{09f73e51b6d0085b69bab5a011e4c3b4fb1c631e2f02b9e06ffc35af27e41e5c5784c881432249c67b9a31a5a8c8a579bd212af3366194398ecc23fab7ebff9cfe0d504b0304140000000800000021004f2a351299060000b015000025000000416e616c797369732f515241434d50726570617265644a6f696e74416e676c652e6c65616ed558cd6edc3610beeb29a63709586f9a00bd047001dbb19114499a}
\pessHexLine{d846632770175c69b4cb844bca24b53f0e722b8af65aa0686fb9f4d03e47dfc44fd2212969a5f5da8eed06680d04b1f837df0cbff966683e2994b6b0259958186efa2ff7b7769ebdd058308dd9378a4bfb4472cb99e0679845fcaad53b0af39ca71ca5dd579659ae6414dddbf802f6916560c7082cb52513902e1742ca755a726b4049bf644a96322858966106b9c6d31265ba885225ca89a455b95f65d80461}
\pessHexLine{a6f43b53b014a134b478b8008da99aa25e0093c1e09e2a35470d25f9c0f4a20f1bf722497bc3b617bb07075d17a2481528e165c9a42d275b93427002ea5da907c3d2ee9047bb3bc7b46c0f1f90f114778283dd83e548d4139db15d99aa8ccb5167f055e3e72b2e3335db614581d96326a668c2b1fb1e0e133b8a10e3bcb3ee900d051a7884d2e0961829cded7872c80aac6d3c66199b304dbe4b45e6274569dd}
\pessHexLine{163098862b346807aaf09e4dd8fc31326d87c8e8caee7ff5a5fb89a242f329b30842a574bd5c1acb24c17debe8e35dd8e6f63b4c2196f010ce7ff835a1fff6686e4128e26a4ed2e06604f5785fe5bba7259f424c03103ff85e26099c7ffc33aca6591aee551f56b98fbc943080cdaf41e7a2f371fef1af289a32cdbd5bef8fe098cc1f928d0f4be419e6c41e63354f0362783f0b583f409cd36f4770fee32f70}
\pessHexLine{9c403ca5af03eb36c5c7f0f76f10d3fd643073bf6e2b2512c2f990fc807ad1d1da45e42c3890730772ea6cccfbf77bf3fe8364098a18ac344ebac0069a76c5ba0e64cce6dcd0873fb50bd58388198d1cfb110f219ef1cc8e4127977ad2acb8e851374239c12865f85d83c7c1609ac026ac0e1388f39f7e879c6cae1e31f591a05bbace6da148445a7e5fe5e9f3723244fd6f79f8942c9386e89677cdd0b59e0d}
\pessHexLine{1774ae21dd2481130b78d36cee5db8d5de5e297dcaf55d160e8892276dde9ed67c7cf31c5fa356707ae2e475833266de113b5350e632ab081f8eb8b1a80dccc6dc5d075ac6a5d317b73e2f8500c1862848f81aa90ddac9f408ed06f3ae90ce66c64ba7cb9220cd7bf5f21d2fcc104fa0c9edd829aca36493d8b1e57ee4f53395b95c9e38f69126e74a4ff6041bd5fc0df738a64f52b71c4e936ac2ddd31ea1ad}
\pessHexLine{3cdcd3cec029789b4e33e231e54eecedf69ca9a417171a733e7f223392c3d878257e4433d2507c074355caccd0f9fdfb30ee3fe8b5a010152e3231ef7a3b681730ef790106b61bff05e616341f8d2d0d3da51bf0e3c1b95bc7a6226808ff81bb62ed04bf05e4f4e126456c09a705c37174fdc5b9e51e9387d1b6bbe9ed514a54c5c557435b66585bba60a5a63be91ace2d8c6be6bfb914746f2da85eebf27a74}
\pessHexLine{3f7d6a0a06c256743f748d84af6268790aaab454b19acea06a3124819ee2ba4e83f66254370c8c32c08e35d2bea05755df62a888f9e3aa46c454d0812adb08fb84819b8867742cb70b182b416ca2c0d1d9434eeba803e1cbae096822e3da2e2a2321b95a6955d3ac1b2627136da6d5fd428b70faf3522e6c6f69e88b2e40b6a0e05779a81b098d5d593b6b72f82ad975b5efa2d3d076b0e5d8b422647c53269f}
\pessHexLine{913a9c51654d1a4e077ab488e8edaeb1793367aad3eb2cade46abf0ce072260c8613ebaa1f133457f6930adf6d5c4b6867937a7ab69a6d9e46d4098a456fadd744314d7d336517403a2686e24a11bc29a68a369d2a79b96aad93ab0406aece0e2a7f2ef601bd2b04d9f9e1db8965e9bc243b20ce04641a481a54c1a9471e06265749b5541be3d9cf72aaa4b5b018ea82d3712f3c57683683a36ff77b14397a7e}
\pessHexLine{987a3a94529ebe431ba502992c8b1ecc48b9bcb450273ee2a4aba104fbb595083555db584e02c5a68c0be74853837d63bd8d1471ac63da7405c313fa55499c142438f17ef522daca320aa3a9a5bb15902a06c949b8368398b97ed2bf10e203ffb5ba3aa1e55473052dcbc4f9cf7fb8f9be4039b26337ee0298691af75b5a13ae8339a571d7cc5fd016ffd6acdf6195b45c8a76e5c6565bee3b9d155a0a410aed}
\pessHexLine{34dc65960ff72191492cdfc29f7c1e9de5cee97319a811fbd3ea7bb97e3f841ba16853602984b147354d5afc0c6f66a22183d577f2d845a07917dfab5bc4a2f588cde9fce89ad249fd28f58f3a90b4a99975b55c53cadeb66fa0f517847505ed7fc9dc6ec777c7124b5db98354bb7ce83eafe7d767ca21c7fc8a30449d9afe2b6a7363da4e6fd31b5cc6a24fca3af7b302225c9aabbbb76d217aeeaafe6b8dc4}
\pessHexLine{f2b6e2958ea282db1c0777ef30aa1ee1737579758fe78e670d07eecc3e7aa87763719726d277263827bdfcc496fd928676bda14114a1ccdcbf757fa0fc07504b030414000000080000002100da0f2b7dff0b0000a429000026000000416e616c797369732f515241434d50726570617265644a6f696e744275646765742e6c65616eed5acd6edcc811bef3293a377238a63d2329bbab4009463f8e0eb6572b39}
\pessHexLine{3010433be090cd61af3824a7bb3923290890431038c7040872dc4b80244f907bf2267e92547537ff66c89164279b4b04d8149bd555d5f5fb75b7d822cfb82493d44fee0413de37979393d7179ce63ea7e14946a388058ca67292ce137a920969b15d335efa81ccf8ebe27637d95bcefce45dc6c3dd6413be7898e82d0b6ea8bc887d417713fe226551c61767b7342824cb52cb7afeec47e48d2fd98a92202b52}
\pessHexLine{49b9204042648c038b9c253424b91f86f0e034c85694df113f0de11f588308e9cfa9f0c8db985af899c38724c9021fb92b3a64246214fe8cd339132081ac1967e99cc43e4815a8992f6bf11e79f6dc4afd0515b91f5072717675d55e846565394dc937859fca623149e6e41d4bc36c7de2e7390d2fd82a93ad91b7fe2ca1a23574ee27ab8da1135c1a2c46333fa5a9a0c03ae34cc68bb77e4ec915f5791057a6}
\pessHexLine{234ad02408a8107a8e08e011926336ff3a07561004c2b2d22c453316129580c506daec82ca69962b3e0bfff61c58cb19f5a520e38317f8b341704983539acb98e057cbf2a5e46c5680d1dea3ad13c238d8a50818c8b826a972e756389af14640bfcafcf06c05bf08502ca14877c2785030691172016be6da409a85d061e2059a04a364edf350459de662592b1fa21a17faab2539241f7ffba75f93f76fe82f29}
\pessHexLine{cfc8f2dab272ce56e8ea9046e0fc24baa47ef87521c13a82d86b01535e4180e03c87d8a1e600bfddc36f57544a881941802c74c82168484842255993c323c5ecb5cf6f50e310cc84446449ee2baad336d5491652907878b406f6cbc3a3a5a3a7dc13fbc5e14b96927d878cc898ec29063800ea79094de73276470ef9f8bb3faad1532f2b24f9d79fd50b6a623d4ea9cf5409a7c75d32a61cd2928aa6a8a848c9}
\pessHexLine{77e4e8a7a8a21780afc0d4a0f6cdf0e3f77f7b31049f7af7e09e6902e116c1ffc0d75b23ab8fdfffdd51abb791c30c1c0e3c60e61a727c6878c9576748bff0c50d1807891c877c8745e51941dfaae48f127f4e6436a7f082a90f96a0aa8a406ecd19942982f3958488670b3527615009fcc4d221fb5ca53f59f9090b31ad548568c61016e5a706107e42cfe1e387f41b068c61d00affe65420b555d5c2d26fea}
\pessHexLine{9ca76d61f2f5d40b502e301b6e11aa5283bc9b640e54cd0598b84e47c2520b6c9d71ba6819723a83421cfe97f3f1bc4d7525697eacc45606d074017ab6612eede90d5b1145e68dc8c7dfff858ca1420eec73f7c019d86bc8d56fc7f836725c78b673f8c35ff5bc314c1b0f9446b33b60c75209065a838e273fa8cb553b8cc1b6da6b1eb4ca5c806ee7dbd2a7ea5bbf54cd2a53bc40ba3b4236ee815e22e16bf2}
\pessHexLine{dec8285bb298d2e5f54f48b6a0731fe60731d611f2d81854869f2a8b3e2e1af50410c469c4524aa016ed0ef8699e2577294430948b29993a9e844a072684d5cc832c9d7367f8b329942c6409abdba1052e14a8e82d3435443edea248a6099dea4724c18276adcb05cfe6dc5f78060a4db756536a123b8dee672b4650de62b991430909015b41dce50c0af1cca454bb334ae8bc75ac0b4a43cc448541ec2bf5d6}
\pessHexLine{60af383a44f655348e6518dc8e459c010d068a2ee55d29a518034b5be301a28533c71b0d559e75cd317af0ed49636c20f6c70f7f206c084655aa202fc8549754af636fe40c3b88c66da2b1d35dc2b0d700fa24be426a54b240c14edd322a489b45aaafa069a1dd601a6970aa803320d728d1c86ca8860d353a1d6c48ab4ef50c9b9f32e9cc0f6e142978f2aeea472540be42548c361295b2b3ebcf76e504fd88}
\pessHexLine{732761c80175b69cd66041a499b0c009b864c4bb55f51072c74ced3c333f2a92a464d11929fd5343164585a0381b5d7b63220f4c80201a10379938438348f5eee554cf30b56542ece647dd45260eb9f100051819419c655a84a17dc9b890d5be4a55e819249dc4914b1a0993768ee3519482cb0114039b2b88d2f1407f1c34551c2c303a5db3180702b22243dba838d65ae8f4e863327215b90ae132d3cbd6db}
\pessHexLine{346ed97a1f1d28768cfd56d71085d5e2045f3ffc0693a9abbdf627b82ac971c986ef66b323e75b7cd69dea686f96aa2cfb9459974c783f934a91659f2aeb263839f9847026e4c4282407f6be4217710b5dc4065d208f125f2856e50bf85df5c6130535f6077210576043756a9f2f9e86b7945a601a8170a11f46195f00ddba45d706656d3391eecea0193a2d90d56d864d9065b83ec05783b0da2e846433e943}
\pessHexLine{c9006810d361cca1b96f02c1325db6e0a06eee6a66075088f9f6a0860eca19af885d354a0745a27776e40de61c7354ac33a76472d9c56457d660ca292e5c7309055be4244b933bf2be19b0885d40652179819b7278fbe73f48e0278131f354f9076beeb4948f6d75fcc8b81d41a8ba95c7b02eee98d80a7298e9e85ea57f40b4a0d213c502d1153cf44692815e803e1078f961889fe041ec57c69697eae9548b}
\pessHexLine{39c2655421813f08ef1abc952da650ff35fba966cfa3c4191a2aacf0d322652b1c907739d523803baf6ba6905a8f34250429ac3d564efd84358ecd1ac7ff9b35ee864b913ee821808525cb21f41005a5c562067009309108621a16090d2d7320f8738e7087e8cd4879d857d3b7d1926e8d0a2b95bd6f1b2f9994fe24d4f4ff66f8b466f8243cd9e89f1d28b7bf8b563b9dba9d6ee0c3f1401f2ceaf3d5cb0a8a}
\pessHexLine{7b33a6802080ae035d853a10a1aa48ee41c5d7607bc57657bbdefb6acfa926957ba4cfe8ef2d9c50c1c0260ab4b56a9d60522950965d7b04b26cfdc53588753073476e892df7063307159a35514537f4b4bf44b0e1b80a73381b271c137067e907633754c46ab5dec5e5305e9c0da7a6fd76ed26da6db80f4911cc4ec848c8264884356f8be167d0962f1b42ba7bfc1398ab367c7e0ad962ffe777200efad9f8}
\pessHexLine{ab69ef46589b72beb39f6c28d398bdd5596a14d5e830bdda1babf5ad81a9356c372082a0a3b45dbdbdeada5d4da93653ef26ab640339823ed8fa6e92e7c814885a3ee09d92f6da1ce700e935f1cb1ddf063a3a196e17a4c7a1a49eed9a4e05b7cbb1fd59fbd4ccd5ebd5e8b3c31135203124aa7143a136ce2085bec983546612acc5eeeb1bb71c6f6486ed1b3cddd961f399856011a1bf6a985c5efda8b98be2}
\pessHexLine{76585fdbb15b73cdd7400b60c54478d67106a1a4b93e2f393c87d910c45cd76f40041ca3c8e7731a5647242287afdc4f94af4caad9a0771014dc0fee484e043926bcdafbc47891b4c402f76d0aaf2c0547635492e32c4bca9392ea88c400177aab431d6c196cdcdfea0f4b258737ea8961a09702da570c10c45c9905ea41538b52e0b1353f89d479c48397677909e5742168b416ccebb183275f8285057d4791}
\pessHexLine{7babc3769d5fa836f669b29bad6cb77045d927bd0a23d461e33a71c3ac3d1c307aeac39cedfbcb0de72e5bf6efe0f91273834e6634617eba79f3eda99b85252903caedb8cf248db8843874cd198f9d442e8fdc728d2ee88d7561d7f5aa316019dc8db0e9490a8d2c3713a34a8bc38e6bab2746faeae9c1add3bd3c4d6e9d5760e040f5eb8d3dc1eee971b3936f04617568602250db7a7f009b097d95ded22e07}
\pessHexLine{fa071d3cf7a511997679b7fc5419b872af59262edf35bf2b2bb8aabe1f0c5650d10f463f1ed82b0510a1a03bfad37af0057cdaff62afc48e8efbe5605deda86d988264fb83357238f8aa8698e3010718bb070f18572da2fceb06f4e4591a642134047d314b387cdf87dd37805417506cb59bea28ad257afa8c02ab54efacda5b90ac434a5c67580331f585fb431c7905ac7ea0a85708a66cb5589b1eae29a22e}
\pessHexLine{2ab0776bf238d6b1fea890b58dffafb28207d494510f128bde1ee3b668e9d4e67c7c1ad4b0545f10ce70e40da6180bae7cbcece097542891a216060814d60468556fcabd3c43f9e05ac5a948a32c091fab849a52a11e0d101f685bbcd4e8c1a6a9b36c67e3ac1cc23f55ea76bbdc25b66c99955cd3e47a7a5c89aad71bddad9cada09d2ac05bcdcaa47aab655526cef40677478b6aefb33a1a1529ff5c0bf346}
\pessHexLine{9de01e6ef7f9d5661b5638bbaf6c6ec6a3bae8c6cdc5a4829bc61b5a716d9dfa9244cb3657b420bb1ed357ec305433d78754875df3f44dfbd14829c4a3c42acfe0d4b8da799c37637dfb8fa53af679f5a2f7f7ca350f46b8ecc108e59cf7a3fe524c47d1ed299dad0bedfacc5147e6e639e4e6bba96fe6505c552a47475a75cfd0734ffe10e78d77c8741e398d1072301df0dc1803d4b2282c04fe75fdc9dfbf}
\pessHexLine{01504b030414000000080000002100e27a0dd68c050000761000002b000000416e616c797369732f515241434d50726570617265644a6f696e74496e697469616c697a65642e6c65616ec557cd6edc3610beeb29a637a949367580f660c005368ed3a47003c77650a086bbe04ab3bbb425524b52f2ae8bde7ae903f49c4b0fed6bf9493a4352dab5bbeba4758018b02d8ac3f9f9e6e3cc4856b5360e864a944b}
\pessHexLine{2bede0edf170ff872383b530587cafa572c798eb16cd32499e3ef902de08275b84da4bd0b3562054017989423535e809b81942ae67685039b0284c3e0327f34b7416489ab6132b2a52218a020b303895d6a10161e93998f22a6d8db933a284528b42aae9009e3c4d149db4b5c8118e0e4e4e6e7b9b24ba46056f1ba15c530dabba941399071fe3cba335b7e3ab57a210953045b73e58e468edc102f3c68b9df8}
\pessHexLine{08fa75b071246a343f4a55e8abd318dadaab70645f9abc910ec2bb7d51d7589c8a7189165ea0b2382ca7da4837ab4ee9649228ad725dd58d6311c22df7d6128b6ea46bef492516af48b31ba3207b3b5f7fc53f49521bd90a8720c663836d84fab924917408bb70baac3183b39794497a82e139ecee711607a59e3e8374e79b2f535ed939b1208d52839c0119668f76b22c495a61a477ea974edfafb7f49dbdd1}
\pessHexLine{0aabda2d69c1247902a7440177a54105b2f410976289c646f2a0674a70d7273c1282fe1aca407245d8e8c601c13ad1a62206803650a1b08de185e8c825893d3ea59e21054ea2dd5372bb7cad2805694b8e9f3846290df93af11c1a66d9b60d4669d228b886bd6f1388b40f893dc64919d233e8221942cac2ec3ac947e9a399b0f81de91e8ca5126639aceb720969d8ec3019e49126e95ae2c82fb20941e9056b}
\pessHexLine{6c21bd78cceac9e3ebc10eff79467cafe8e03afc205542a86a83d55d104638bf1f076ff12e722dec8123b612f2d1c1774a723a885cbb7b7c2edd024d13e508ca96c11c2fc900c5830b070b7a3439a16361019c67b879ff17c577f3fe6fdac967424df173427e1921bfec20bfc8886e7bf0a1506fb9e4d5016c42ed1e2b8ccc15e5f4dee047b936542bdd39490b1f62aed5d40ccd3468b6ab340715cf05d5764e}
\pessHexLine{0559fc70c2064e1f4a45fb07f346b6a44d64abdcb1afb4c285c85d30fb922cde85187dbda4fcdec67873e014f9aa6e94fe3a97ffaa1d53c1ea881b664a45823c05147cf989a54456791d8a7a2eca725b193868a9236daf8a70f3db1f44548aed23f9324056b8afad0bf5f25120d0b6c35b601f6fd6966cbbc7210a7f9bb704b2e922c7d8877c9dd782804770af5bfdc5b5b2aae16ca3d2c79b031ef978ecf97a}
\pessHexLine{ff980794a97dbcc19fd068989faf76d312270e8c9cce1c891dd250c0b24499a204ba504cb65a1205c640988009aab2409cd71d0b4253216a3644a16eb420be38f6b91f43b8dbc436430a63a3494449b2dc5958859df148d1f5a4528cb1e4f623d492db572b7563e9dad9866e9f24812b6d2efd5cd293ef8267a71eaae8dcaa56a7dd58350c7e403adfdd9b67b006428c3beb524a35c4514d83d48f65ddd47328}
\pessHexLine{96dc25b71ebf035b16285e52cff5d9fd6837e2a100e4eec3bb02eb931377ec6da4fc78c836530aabe4a90da3a9e07ed6273a2f9b2264395688e0c0d398cfbe60842c939c3444040ad192326174a38aa49f33c748deb025a16c3764ac653fa4ddb385ab6cb74bed89f84a292f6e67bb4bc92ae145cff4f1f9ff4c7e282a16b1e0aaceb32217755edd95ce481cd2196587d637bfffc9fb8312d5d4cdf83ddf98c2}
\pessHexLine{d07b7f646d836fe59cde3ffb59c51e5853cd7f1e2f18fdfbd4c4e30bc414da78453e565fd41553d9abeb90fdb0020898125e04cd6cce759f1d1bf0140e691a1587a5df908a59845994585136148993f8bd72489f2bde4240d1ac7942ad2e5b15f66d9c1999febe7c22fa9cbdc05c165c650fe60fcce2e7e7637a4d4f0f8a21285d9b851fa4ad1b9d998def7a1e6eaa05ff95928141a1f653d8c4033fdfd23749}
\pessHexLine{faae6323b4e4c01e58dd981c63a1a56d1aaec89deb2c0cdf3c54f69c1a4d8cae46eb1ff0e927f698be4ea04d12a44a4bbf9bbed4ff01504b0304140000000800000021000db22cf916080000d51a000028000000416e616c797369732f515241434d50726570617265644a6f696e745265636f766572792e6c65616ed5595f6fe4b6117fd7a7983e4542f7d6ad81be387581b5cfc6a1702eced94e801c5c812b}
\pessHexLine{71779993482d49ed1f5fee294581f43140d0c7bcf4a105fa29da6fe24fd21992d24aeb8def7c7650d4f6dad2901c0e677e9cf9911665a5b4859164c5da0833fce2d5e8f8b373cd2ba6797ec92a9ebfe2995a70bdbe92c232bd8ec47d23ce599ef3fc4cb13c8af69efd0a5e322b161c2c29021d340dc0543cb39a1550b971d8494960328789c0593868659dcc00c92323e4b4e05039e5b054fa8da958c6877039}
\pessHexLine{e3a0b4980a3406d51b91d71c84018b72332383a060634e6d53612cd74378b617495672a700ce4f2e2efa0b88225571095fd44cdaba1c9555212622f30606e179c7e6207ac17256329db75d9ca5272b9ed5dd6e17aad6193f163aab85ed4f440b0c0d3dd989cc548ecb87af84ccd5f2985515c5655c70d313bd60c50245cfb9347c544cd129765652fce01c7f69dff552646fb8357e6693290aca91987e8e1d98}
\pessHexLine{55da449154385f59d5966600835142f3a3c8709baaca2da564ab179c693be6cc1af8dd6fdcd7560784cc735ed9996b8ea24a8b05c3a8162ac33009692c93e8fc6f9490b641d791b05ff20c62090770fbe71f13fc738acd6b5c401cda240a0f2368e443353999d76201310a20deff934c12b8fde91fbe37b6a278105eaca297492d2185c33f809e14bd97db9ffeb9b132e713e02bcb65feb93ce3130b6f477084}
\pessHexLine{e65ce29cefe07563d5e87af37c740df11576095b044649e7251ec1ed5f7f84a3049633ae392ec0aa3321d187defc8343788b42129fa24df84aa62d6045c695cc66337c5c6238e15b180a5900a3862b88a99beb842e700d2b7400f3bd348c372df892b819845c3c640a7cc4d018fe315315e8b914c7d364e3b513d1fc562b587c4ad3a38b6115e41933885d6f42107d0bad1d7cc5320b9992534dd6c7ad5d2922}
\pessHexLine{bf58efb60ecdeb680a3662a89d1033c6ec97b3ce5995deebbb7bad2b599562fef8648771f51398d743df304cd631b3ee84f8e38c37655decb23efb45aca7d950f5834c857728c6da63b8c6ac9952062a58d531b975b77babe5441539846e4e64b00c627142f835596068ea32a50fbd5cbb4ed98cc9296fc6518ed8e9e6a4dfd2b3ffd794a4c21a5a3d1f1e2b1aef21bf84d757c33b4bf67652f0a205d3c265fd}
\pessHexLine{b7739f8331d9bde45f73f4c3fc3a8ad878acf9029a7c7dc9440131ed72bf9b70c81956589fbbe3bc805c0345ae1218de719bd469292e5f8796dbbffc00be2a5db8821c37fa47798eb61a88e70787f3043a1305ddb8b6fffc0dbe525874c7ad757fa492d294f233b656b57d80912548d03d537d1dbf086c25289c878e387ddf1b3f676a3bc3a6c8047b1bcdee2f95605482da3b4640fcf5672aa7f256ba059f3a}
\pessHexLine{8234424e2398c4123351ba1cbe0aec06e6ae4fecbc122f458e195d3bd1915245d289f1c739a5f57328dd8e6f7dc90a81b3adb0cf4ef7bfd72b7e0ab7d8d5f0b7f8bdef7e5b85e4f1f773e291cf1cd10b842eb040c7eb061bf65732f366e038a4c1f48015cde2520b0338c6d341247d5143030d124286c059bb26bbc4dc84ac47492e2da60535d5ac348e2a1219e8f194665533da24f3dbefff4ebc030edc36ea}
\pessHexLine{d1e58b1991af0f583d46e72e0c3c0a6ebfff2e6cfdb78f752feceded88dafb87adde7568cba9cb301827a459711cfb68e1f7208e03f97e895ec6714dcbfe60e5a3998487fdc43fed2703b7b2a083faf9c6b66484dc19b7740ed1d0d53c5cb0226941e2c750926b191f36a46ed4003fc352e5299fa3202d2cc43d2d2819a2f7a5497163cce6c975d0e68bcf7657e28a2d9372ce8863e70b6c6ebcb179e940f9c0}
\pessHexLine{6de4b9730035ef7baff8c7d61f5b63f707ddf7fda47d455f11d16a69d6aa53bc660c8f5c88eb03f8d9b8247d9b0edb865ed9267f76140c1eefdb014d3894cc1e3363d31b1a89bd7ad532fe30642577bdeae5014a04335c575bfc66ae266f985fd7619e475ed46357c7919e6cb9b16fc2fde13ddc6aed39342c710bd3f1fd1a1dd2b7d57622e45c4abe6edcea03b1c26a8f273c6dd783ee7ca9d3dd60dcaf3cb4}
\pessHexLine{fb18fae8f2664f11d1d90a4f0febf1439c33d84277b205efb00b0036306fb648f0402f9ebd335bff388998cb6698c77626eaf8a933754247bca74cd5fffed74726eb4dc97894099ea879928d9cf6981838c4bb2ae1fb75e1b66f54698edc3b4d129f137c2c3a939455d14ef29085632a6c5902e6ecda5d06d1f14b10d799b1628208c9548e0ca9a6e3c69deb21a20d9e2f7c1a617270b3069ed1dc2a65aaa84b}
\pessHexLine{695c57d2bd8653556bc1f51e7397534b814483c886e696e11125dfcd1f5a4e3dbec647641c6565d70fa1bd7ee7c686f3dcd0ad84c3ee857bdbee9d6077dc000576cb0bdc01d43e2cb89cda19c989d5e51ae56e48a761c78e692f331e4df15c2ecc0a668cc8dc76f66556732173bedac258bb8d3f0865de33bdbb9bb81013eb9fa4bb8adc75a579af76ef6874e24c275d9c21611c53987b57984b22de0e621859}
\pessHexLine{ea52a2b0219d8835e72ea4ec84c0c81bd4b9150d880bb8f2ca086e78fec5d36851707a25ac158a6dc1ab89c8b14204fe9f41cccf568171d76ce1f2efc9004779acbf03df8fa54ecc0957433a1c782b3770aafa47438c881bec97a13b9334a019c10d06e559356386a021bfa9a71e34f84309c919b9b9dc0e192c642b9fd5a2e65ebc73834e00692004c6b2298e10a411a90502285c79a30e444679172c29a564}
\pessHexLine{7fcdfb44b879fd9c6722a753e6c9fc91e1fbdf0331be79ecb1d62b5da09a0b4b54e5711e69f271c12d5c513abdbbfb1f0a6f0f599fe571bd08807307d19bce4d2b2c70e64330eeff17af3c62dca5d51bb4e306db167ea76dc0944eb42ad36e6e8c9fcad4044d5b44112679faecfa1fce7f01504b0304140000000800000021007b7c7c436a0b00004a28000028000000416e616c797369732f515241434d5072}
\pessHexLine{6570617265644d61726b6572416464726573732e6c65616ecd5add6edbc815bed7539c5e2d69cb5a5b497be15d75e138361cc0bb9bb5d32eb04196189123696a8aa486432b4edabb2268ef8a16452ff766816e9f60efb76fe227e93967861449fd440a9222016251f373e6fc9fef0ca5a659aa0d9c2422becb55defbe6eae4f4cbd33409b534f234d55a8646a5c9951491d41d65575fa8dca45a8522ee7dab92}
\pessHexLine{289d9f8a2c93d153759b9a4ee7d3835fc1a51a1910304da322161a6685d477209208e25444602612c2499acb0432da03b118ca18463a9dda399199424b5c2832d983834f3b8998ca3c13a184a767d7d796cba75a660257753a6986949e89612cbf4d75f454a7632da670adc6898cea230b794ec250e6796de04a2437f8b5488c4ac667499846f8590d3c566365727b0e4be9f6af903e41dda5d3ac30c40ee496}
\pessHexLine{7aa7934b13a4193dc354bcbc90429ba1142687a35f1fd2bfd6822b193e969999c0039cee7432ad6e859110c9114c443c3a89228de75fb2dabc391cc3fd9fffe9c36b03997dfe1378af727c3c570918b87ff3777eca7c1c623dc11ce613a965072057af241c0fc0e0b34c8c5632a7afbf47ce53dd4b47e7098c8a0454456df05b78a40ccee3e457c220293a4bf9bd5b1193f50f80bc05d2a466486b60728051aa}
\pessHexLine{ad915562e4586a88c955d2911b43c5018aa6a2c21abe25f1691a49783d07e26321eaac54c01aa13d778a4ee76e3a414da0bc00a56b10492fd97f88e3039ce8e54666e0f584566632954685f8254c93dc80d7127ee6fb3e7cfec7759ba6456c5416df8197c69165e308391aa134133cf17880ac7837c7031c3c046f7887360e5524fdcd54451459821afaaba8e1e0d1466a9a4ce42df9d21c5ee5bea38cca7a50}
\pessHexLine{6d8bc89c41a7b20705f8d768abd7496905abd852876059ead799586ca6b3b6d8fda0b19b5debec9632492cc722aeb20b2b957c8bd205f3ad72b04188ae275f8ad0a0fe87125d4f929b75c22aecc1688114731177018f32132d25d4343d8cd3f02667e2eccf29054d422e2a22f64f248754a76d1f0ddc113bfb2a3be54a7ff530bc0a59ee49788f754598e36c159fb4126edc2996dc842615c5277c0efdef69f9}
\pessHexLine{44e390a3a861d08ee85b5ac23c54abf8dbd2c29bf208cb6b4911bf2c2d6506cab88ba58173b2b4d78eee19ba202c14e0f724f16d09f3d6f386032e1de3ddeecff66e7cb8ffcbbfcba5a5bb0dd6272e62657887f427e80f3051a41e6fa5003d93d2d7cfd7454faf4ca84c0e40cfe1b923c43b0326d705fcd3430f0ee40c4782d8e0a12f78033b2c1ea6f24b5332744104397373e40694a8efd6c7ef6acda3549c}
\pessHexLine{efa7193a3346c4f3f6f66e99f5c7d29cc5721a50f6efc2b6dc031e76812744d5116b8f234b77eb76ec362cd52df3321bbf0b5f67f681f54315fda40ad17261b904f2240d034a60b57478e8af1e3ff22dc955737dbfcbc34bb9f570dd4483da8a94bc66db03bf8b4707afa44ebba456ac9745282f9f75efdffcc33e3f7e626477a2bb1c915d0a35f21472acfb377f6bf87480e5a60b4ba3582e9cc98a1853d374}
\pessHexLine{8a09624634acafddfff0931ec5dd8bfb1ffed3e9dc62fa6388f07a5626ade75fc9ef903bdad248784fb59aca00f3a237a7bc7489b0d0e5b66891e5f0e95a1a425139e0b2a8cc008ea6c759bce0b957bd239723a806235725cb8964f5804703791186d54880475c4f451c5f8713d415c647a6f99892187f661aa19b36777ecfed6349eba29c4d3373f75ee579fe620b7916e5edddc5b088abc8a5c5ce8bda468b}
\pessHexLine{058633cc315878128d5d202d12f813e41e030991d95d5a70f9ec30e71896ae5252a221108cc81770a54a04a61c8bd7d103f3063c5b00695bf1ca6ab78b1e974a9f264cbec06bf0bb844628fc7148e5a8a85ef9c0f88db54c8525a06cd97050ab4a372dcae97ad9f1e6c7032c8c587d7afd5af9715b42dab2b137e2bc8c70d6d199d71da051b0ea79ce8acc688b6445ec83296861416c2c70e0b0ed1a73ab2fdf}
\pessHexLine{fa14c638264cd1a32604614a883015736bd81bc5628c1fd86729ec552a4fb9c64eaaee242267cf20aec815539201f3b8649c65f138a11f1459a8a444f2dd8e4ac2b860f7d0f20f480a676a44c358e4b974b8a93007e9e800051c4b2b26ea1c4171be849f162ac5b2f2c1fce82d38ea1627befb328d10d723a87a89df9c97581f9a9578873888eefffa2306422c93b1991062fa56451869c7b814b3d4747fe6e0}
\pessHexLine{96db72c51049bdecf59d5b5460ecca72c853fdda94dbf8d8d9e5987cf1c97ae7a67f8f544211e2b6f4e6cc913744519b2e19b9f548dfbba511444d783e4f1e936a0f3c8a04cbadef467fc47e0065868ab3b7a0489bfdb64392e5e13b00ca4a930c68ad0ecb0df46df58e7e0b876e542805ff90d1dcb20677d39c156b450eb35167c15c2d8f7ab3e3c1cc77bc40cb9d7d27a7df9b8acc59d2a3367d48d91a3b74}
\pessHexLine{2f133a978fe89b17f1ed45937b9f57f2f6d62d478f29fb307064d5088616d392e5b74d4e9454129750ca8b1a5464cdc3658c152ba1aeaac4ca5ba4eef3dd52b705f39736b4acd5d87d393c3f9dd993ed2a7ce43584ba3f83748a1d664580427a61e31a095b72c0e2122aecb10cec07b230c393b15b4073e55ce809afd531d88bcf1cfca2c148ddba9d412e31153bfa9c6e2c1394b1d8dd60bfce0c278a9620bc}
\pessHexLine{0c41795b8e5585afea54dbea2b23c9fab13bba3c96a5e6848629c086f7a4ae72c3addd3943f220d3728499b41699a55a3868179b3ea1a45ceff79ab5714338b360cd6e699b6a4d7566bb4adde084a5dfa552c352a2a0cad54c123569ac4f353481dd5bd4dc428e0a556940f7b0556422d058f8a74ffa74fd97a835600b4d74616d326af65f8185165d387f01454e35ffa2d349a7cad41a03840a0c2f9e219690}
\pessHexLine{2fd1ba8c2e0f62c411313dded0c5df0269085753f9a226c98d48b0e7e32b9c35d733b43246002234d0254713cb82adc09b00055d7be51f0e9bba9ad5cae0362f6d4ee40cd77a96bd011c3ddcab00c57eff70dbd4d86ab2eb362e0dc9275496dc2a38788b6d69975af706d92eabd1b11d242ab6cd261a99bb146a346d225ad12f3c137a2ccd07ec1af85ef19d2c437dd1b63dc5c7da20a0f4bd50e4e6f2cc7506}
\pessHexLine{68a5fa692b0379750c594b356f36fffff8bcbce7f41e1e1e1eeead951beab7a0ef7603ea627abb5bd077bb010d4ba7dad1379980b367a35cae8cadb720c941d539acbc47dd019d7dac416061965753588949bc55d7cf0d18e4b7aaf08247076216a97f275405e49ee8960dfce4f78e7608c8c0f5f6814dbc1f6775b32cbada8021d15f14b86d5dcba243c6785eabbd0d651c57f27b0bee4e950e0b65705e1b35}
\pessHexLine{527441d4eadd0efdbafd50bc27f67de45581ae9aa78526aeb97372e4db0d149a6a33bada26106c75ddbcb26094d6acb1d8b6ad846fc342c551cb2fec191b74f3b6f2ed40df24dec537f11319fb882157f96efaca315aa6c1b57505fb2eef377578e6ef79fdbde5ebebfd23ff3de2b6169bbb2138678435186ef9f5cf9a43f9054c7b8c696e741cfb8d9ee80504bfb240f3b67faef14d81e01f5b5df77932cdd0}
\pessHexLine{5a2a146c4f37781a4b51faeddad6e35246f47b82b2cf70fd41485b41cb31728ab3eeb71944bc074fb064a5d45fd8b6c3fe22c5fe5481df8f5343d27cc98c76c68c439fab9a944d0d08bfb60bd3bc7a25dc7ab7327ff13ec3c3954c02b0ad57ccef0e85fffb2f26307f6f00860870abdeea7a78927f3f43de9c3ba04317c97cf5d2dfbba097bb2e5ccb8be9328c6b8b07d515677fcf7b1f61edd7ce4dd0876ee5}
\pessHexLine{d9ad4ccc3287749697ec5fe09e3d6f8e7fbf470ee8db7e7fcfd488a08f2211bea55b26b18142995e5462d075427eebbab8250a9b3de5c5b28d5c3bbcd6369656cab4589380ac101947ba0ca73c90b3f2860bfbf8b13ed163fa11c72f3f2352cac90b096661c6bbffe1276f61d1609816d5ab0a12b9ba265b758fd64752681cf772d56b199cae7056105a70d3df236ebc35e5698dc3bbc3be08ba5f04f4ea04e0}
\pessHexLine{979f211471e80c17d4eccc2a6ad8a96e809ac9ea2e1364697c976026a31455b15f511fd8aae16e0d277977c25df41a2676e061e171efc241074b0ffd5ff52bbcff01504b0304140000000800000021003d462fac57080000541c000027000000416e616c797369732f515241434d50726570617265644d61726b65724c6f6f6b75702e6c65616ecd59cb721cb715ddf757dcacdc4d365b21ed6431255a258da8}
\pessHexLine{92cb96cd90725415d6b80d766338c8f48b00e6c5243b97cbdea62a6b6fb470be20fb7c0abf24f702e8d7cc901ad9629229911ca081fb3cf7d51279554a0d4f0b96ad9450d11fce9e0e5f9d4a5e31c9d3574c4eb97c9aa6922be5896d4787659148aef9b09492275a94c5e77c75ffd153312ff559b9509ef7e8e03770c6590a0c9428ae320e7cc9120d151d81295fc1589639e80907dc9eb10c2a271a4c583606}
\pessHexLine{8954223878e4152ce7aa620987d393f3f3be169e5756bc80d7ec32e36f4a999ecaf24ab21ccec555c1d3ee4eabc4d32441953b1b67ac98e272566894f3a448ca14ff361bcfc595d0caf231eab9fb6f4491968b21ab2a9e9a7dd86e892ddb249723881aa184e5387a2e8c2c4caea0fd4a07d194055e2ef36aa6494d50566acf535cc76545df2167cb979c497dc9995670f8bbdfd267edc0194f9ef34a4fe0637c}
\pessHexLine{ec79732685a1f7976b18c0ed77fff81b5c7cc9ffc46509d723cf4bf9d8f8c1a8e0e3cf00be104ad3c100fcd45ec16f37f8ed9c6bb294023c960630f0003f2f4401fe2728c6de79ceb2ec3c99f07496f168e14edd7eff773821447c56a47c098363bc95710d317e359c4ff24aaf4ea5c8795c7073096ef04cd51816ffdd4487d11ca19382bf9dcb4d7444503c80d7843329f424e75a248f2c0a17685f9829aeba}
\pessHexLine{304c1a60403229053a1b5891d209cf9d40473281f8228c8220f1435820e972a6d1d09aa3613371432062607d56ceb9c46b4aa4336e515ddbd7006258a6e8870514b527decbe0c6dcbe844c8cb5114912a007c6034540c74d3460f0760222323c0dcbdaf2496df936345090c1f102b95e0f8eaf03e7045863e5ae4fe9fadd89234a0c4305172372579fcf6b26af90c4bd6c024822e710c7b1228ef8d8aaa22235}
\pessHexLine{cb2de11a1e48c559076d11254ce92f4e606a2489d02bdddda4d945824180a7d05db34ce3f5db9f7eae22f46de8bb4314f388084b28a89795598695bb78fbd33f313be54277c20ac162c0f8554159715651264518b5880b0d1031d94d095d860e088b4e8569d0a650efb5e4fc15ab80171ad305e23785cb157cdbc94e28034b639595fadbc840ff8604a8d82a2b3123e79c1508ea4b85040c18917e2979de0764}
\pessHexLine{ecc47a3060fa18b9180ef586c908cf84fe234f802027dc837b9288e33027ec39291af108f4b89e649c8457e8d9e20a93df3101c57ea7a7e7b38a9e5a5780c2c7b5d8131b354df850ec442fb01460d0f8fe7cff7a6f3a2096074989dc2cae7d155e8c825aacc91b81b81cc0213c4685dc1e460289e8dfad95a18abfde067bbe6f516d56fb8798347f7c0bfe91597ee32f0e0e1b56439e6544767b0d8a4c92ba33}
\pessHexLine{448288902430336159aeadb37ff8f8e89b466c728630a9f631d0366e49dc721e946837ebb9a81c7fc9d01c3037b627c737a7cc6ae3e0b46641006929e262e3a811a03e7ecaa422ebf66ac666b9a0cfaf4c6e865f45ec9e91fbfdd47404cee5ae0205ee1c9efcbaa07b049793254f66c429ba34175dfae06446ab6727a7a117728ce97edb11996368094e6d09a29178d615b64981fd3ab2b356d586385027af0d}
\pessHexLine{dbb76630a9691d42201a0c5d7483c320753342464f0292fb72b55ef337fdb74b4bf0018a97b6056883465d9876a794ec54071dc1ba1c3af6eb050ebd32246a9bc0c1031336e730b953e6267ddf2b74ed7801944431cc31ac6dd8523cb65c9c79ac446e75dccd8c16a0941b5bef373e061c01f28a4159642bb8484243267474c24d32618bbecf0a1d174c0fb14a8fb0d4515335d18d5c98aad040adddda2c5fc7}
\pessHexLine{d11957e54c263caa6cdf6343d82d30352f5c443592ca055cf4ed193be2b1253e6a14828bfbb884ee7ba88c7a26a0432a4d14e731fe842f6685611051771f63471862ac45f92c43dfe5f9a8d192ef80a8c6ddbdb4b4055ac6f6ae6eb69e32974cad94e30c4c59ac9d6e8d6cf36d2312b51664f8691f99c37e4fb55babb53dcfdbbe14a5ecf28871461c8ba56515079196d4c9f8ddccda39e20a497d8c101dd41a}
\pessHexLine{bcecf48e1ddbedd843eea8595277917d2d8cf88ea819446294ef8aef3ad00420ecdd1d326d00751f63bb11db7fd876c13a71424eed8667af9a8450cf0bc6b6b6d50d2169833799da70aea3f3a5b736db30894dea83f5904d97f80b727f405d7d6f5e7dff4a6a68fc7767a87eed70edd0871ea71a260f3555754e555befb61445b07592da9c5a086affdbb1c5defd60a0fcd59deb03f488fe5a68dfdf5f08caef}
\pessHexLine{9bfd0b361c75c93595746beae933ba2315f5366dee1f795e25c59c690e354624c74734ef322de63cce797ec9e5262c96cdfa155353f2b5c1c95be7d725aedc83094d5ba7ace2f299907a92b255d4e761de49bafc8ea18bf60960a9828bf9e8095a449538cd2f6b372fe1f6871f80983b9be0bc36b39ec64d7ab5847b7f85426470fca96b3ddec97b04584cedc5a4a4799f6809ec8d3e6d1b186bf67792c2164d}
\pessHexLine{a7917bed10616a39c978fe241685e252377c906695619436cb7fffcb750b1f9162fe57e6556444aae340fa679804915ae5b91b2dac56938f46f555fbbad8364c3c8f4987b81c93eb7020f0519109a6858d1c40ee718dda2f89fa5d5e3ab4a8e820c2a56142c53db3d19af361b9e5b5c4f6c9e88ed1a7b1ef7b83b19ee87831cbb9a458b18f9fa157bb9d888f1d07aa10b8c7439c515b51ef6a53f06375ad9d6b}
\pessHexLine{3436ba34429bb4b476bd924e35c79cfe621b8d8ae955105525952a8b0bbf153c16e3715762a4ec8446f32d71acc6f5f6f8c74b310e3e4bb4208edf47d1e18e75867a46a579a51eeea56d5bd6dfb71f31a9d64a77fbe35be780a3a3bdd66bfb70f4fb3dff03be2b8ab2f2ea68ff30d8fff8931e7aff2f86728bb6773456d65eef9eca9bb173fbd4d9b5f286d86b73e4dd12a79ddc9c84560a9b650deb7b6b665d}
\pessHexLine{0e8d424d91ac071db31baecb657629ef62945e31cfc32bf4b3edffdbfe03504b03041400000008000000210082dce709d30600005f16000026000000416e616c797369732f515241434d50726570617265644d61726b657250686173652e6c65616ec558cd72db3610bef329b6a790fea165c6eec153b7e3daf5283349ead86933938cc3402428a2a1080a807eec4e6f3db40fd0e93197ceb47d82dedb37f193}
\pessHexLine{74019012f54349f6a45327b64460b1f8f0ed0f77c17a05170a4e7292dd4826fd179727a7cf2e042d88a0f13322de53f18a8bd86156eee2abab2bff25e964548f5ea444d24b2af94044543acedeee27f09c2836a410f15e315074afd0227b83bc7c86840b50290512a901c9a0287782946409f4cc7e3eecee3939e951599088da2d6760390e2f680eb330a68f2f062457831e949f27bd2263098b1017cfedca57}
\pessHexLine{2c8ff9e89414058d2fd8902bc7c97909516b01492323ed48aa425ee8ef086edca644a80e254ac2fe614bff38ce900866d67cdf8723b8fbf1971fe0cd73fa9a0a0efd6bc7219d8ea04368e3f12c9b67bc47580eee48a2f85326955ee3811b43b9de83a36378fd8ceb817f7e85933816544a40791c711c964b4572e4259da87cc5629586b9dd749562f716bf5d51a558deb51a713307f0a744ecce292d77855b0d}
\pessHexLine{0a05ef3efce1a281fd5b140e33a426c1bf0bab4241f22e95d3c5fe480f7b7e4e1fdd7df8d3710ac186049d011d810bdaab1de5498e269021cbbfd316403f5a729cb587394777d326f39f4cd524831cc6b860c11025c8e3cf1750d8a95b18fbfbf81b18bb746e7007962be46a0c3790527ccca882919e6c220f655282200c2d4b04e7f99ac853c9e2013d6748f10aec084c63f487184f9f41f076646d05d5209a}
\pessHexLine{c857b8850cd14b5d63bf8c86248ef139511042e8d9790bd0574474a996f12a20183f6a3314c11c0e4b58a926cdf4881562f2a9aacde809832c664384154a8ae960247d8971dcf72af86a16be60dd542d93aa9fc333bbd031261c7065ca473594773fff562edfeb2352e03dda25353de9c4127cb4e9f91718a806f589a776b01033d2a199acf9c7fbcdb709966d132cdd462bd6bb60c2cb6ee042f0d8a7634dff}
\pessHexLine{df7f95633adf185f99465e7fce3c11cfbbe244746d2c253a62be64ea5b1af98aa3517018dcd6d139223df03ccf860640941aa7774b519e68d151e59a5eb9f67841e0665680586300487c1111e039627e53df3e340b77f4ebc7eff138a4fd2a39d5a268ecad11b8f1ae612031a198dd26ecd418ab8de2512783f7256a7f81a8155405ebc90a1ae87a086155b42f67ab9a9da5aa89ac46baee4b58b084b095946d}
\pessHexLine{445a336d0ff2349b251abccc4eced3f6d1087a7c7f82824d080a3e264165826b60a89cad53e4c434a9bd2ecf059685f7ac09d664535b3158bdcdd5cf01ecc3373982d3efa93585c28edbda71d10eabea1cb3e17f50e62c50d53f3ac6535a804b2b18a77a39ae28c2caf3b9133f34319e20d8d4d355ff2ebc9c96f4b96d004ce18f76c4da5ed7fc041236c6ef92e21f92e317165353e9cf5ad8d6f2f7a2c390e1}
\pessHexLine{0ef5b8d26cbb4dc6f6d68bd8d249577467b385da298f35aca3e3661f99e17afa2e44cf09e0b1d6cabbd88564f684677e64349ef9fcfd0e96d5ad9d07d7d55852971ccc5bbf32fb706aa4ae3efe08bb2460d23462520b621b16eb0e098d6847277d194e1719158fb038a40a89c2ee4befb26bfba4fe800a2c9b7220a2c3b0e8c08788a754d05c55d5abdc31e5a33446d7210ec47634541af32fc6862128a4631a}
\pessHexLine{61c328ef1beda99e8eb1b2c3c22ea37917fb8efb384859f4ccba6369d2212649e3d6e7192baa9602733166aed1c4289376012bb12b2c2891fd49d80df28467f1bc7a9c10237853778f30e24260f0e9e21cffb9cd89a332b141136a3422c9bc6bd469821502fc8653f85e817173a82719e9ce653148759fddc394376d67316f18473a299b77438eb12b25316e38c81515686941a1830f7119fbdaa1a2944becbc}
\pessHexLine{8dc39a2524cb1c9312764d4a6006880fefdaefac22eb87ba27c768c45d0453698f2a1699d5d6fdb41faf742251dd4d3c28c16ed2d8ad4e16a3f559c12ac07e070d4a35283d8f5961a074f7af1f0c848f9a28f48e6dadf5e0606b1226b05dbed9834fb75cd75cb89cf23cc2b0a7e68ee492a32843a38eab96cb6cab872b2ff47c0c7cc130b2dfd39b4aaf8f8e1d6cef7bdb872db341c3ed916f4c7a898e24abe4}
\pessHexLine{382145f769075b6db8fbe9f712639312fbf2f96a48b5032d55d36ab5b6dcf6f6a1b7e58e10d5db403f69741b682726e6b0d659ae3b68501dccbd7747e82f93856d675ae9955a7da968218dcaf6a2638576b6d1a1acb2afd17f8e4a3f32e7de6ed7da719d6fcabd04ed625060d86225766d264d173c51c42b35dbfb1611326514cdc9c939f813f17d2dae7d560ea2c8f4f6f869ea0e41137ca1984ba5f54e119a}
\pessHexLine{8c52bfad305701bd41a675da8f4461a1967a3b5f84f85fdf34d5aa6b77139759d8a47679a077b39726b5cb87390ca5ffcc23b3b2610362f448a459d7edd283c38d304f1df1ff401cd401078e43f358ff2ebba9fd17504b0304140000000800000021007d00bbe6771a0000e869000025000000416e616c797369732f515241434d50726570617265644d61726b6572576f72642e6c65616eed3ddb72dc4676ef}
\pessHexLine{f315ed9735204130497bf781d6ac4b16a5d815d96244c5ae5d163d85c1f4101031c01017ce50de546da5522ee72d95cbb35fb62ace17e43d9fa22fc9b974a3bb31c0702851de4d6aed923d68749f3e7dfaf4b937942e9645598b4779945d576915fedd8b478fbf3a2ee5322ae5ecaba8bc90e5b3a2b86896a3b4afe7e3228f4b59cb17322ef2aa2e9bb8dedef19b284b67512dbf2dcad968f4d1830f044c5655}
\pessHexLine{a24ea458aa69451265f30f2b11176529e33a2df2402cd3aba216513e13721dc5b5b86238f04ea4795d8c8a5c8a15c00420c579192d42f1654e7d4419e5175520166955a5f9b9288b554570e6519ac15c307b5d9452543560558d607e9821ce9a19bc9b5e135e55b490a268ea65538bf3262a67a178f0d12887d66a19c5521c3f39397109371a154b998b97d134a3951e3352e2243dcfe5cc6e79dcaef1511c23}
\pessHexLine{214cc30b401c1e9bbc06bc9fe4713143fc75c3517a9ed615cf738cc451e3bf4df359b17a1c2d977246edc2a13f35bd401a6c36d39e304058116058ccc3a3947089ca6babf1cbbc96e7b214e6250e55c8fc7d8e14c786276b1937d86134ca619e620104448a888a17381a55b29e144bdac545b4fe4246653d95515d89dfece13f9df7c06447725927e2d7f86e14d575994e9b5a8ad3ac88a34ca440b95913a730}
\pessHexLine{c5991862cf10e82889c368cd8ff593a1fb488841960d2fe4350e198daea232a5c57c7f290ec59b7ffa8f7f10a75fcbdfcbb2109767a3d1b24caf608c98c93973ecdfe0d3f72b91ebde1e801275549e4bc555f0e2699a8bdc871f9a3db0bf97dfff18dac6805758d57229bc10e6ae9385acd3181ee465038b37d07c5f3cfcc35067a283d8dbdaa79219504278453653981df8c29bc349490099c33160e85d1c8e}
\pessHexLine{a1714f78704666324e67d2f7019ee8efb7eff46b279fe1a99db8c43a871fcfe1a07ddf128ac9a2a92018fe810dd14080e30a877961483e5142c4257db2829f7b0f57fe965de0d5800c6964a51bc59b1ffe557c9ed6dfc858c0e043eee3990dee42f34309108482a2d6e687f0fe59353d02fa8d090402d17d7898e9f1ab5fb55820f4f158436b771b8832bd063815485e51e4d9b5386d310ad49c81e228c22778}
\pessHexLine{bee4ff234b3f6ab75e77d16f09b52a2fe2097282b5a37b7ed0d7bcaf9a3738606fe8058c3093f4304e00334c5ec3990abe8eea904eb77cf63278f3c3bff1efa32f6b790610e2a802820c92f0e1a7bf65e29c4e8b2293518eeb9e64d55424abce59455160490b120f0eebac90199ea57088e019f09cf11bf8f51a7e9dc81a857325a0db4cb15029b2745ea3e2215d641ff3412145f3d2b4c82019b0d312b7d915}
\pessHexLine{5bdeea708c2c7c7938bef46946f15a746653a3633dda88b95b0d8f4a50000e02d4720b106b1cbe5d28afaa3093f93908788f278cc379169dfb62095b5f351988a4388c93220545172ea225a385547ef3d3cfeb103474b02448216a3f50f16b7a0ae0d505fc07cd83373ffdd7f6fda679dfd7867ba91666b7df481fd7a7454e0ba3cbaa3b43fa2b63edc45840e810844bfdec896226002452345c1f8897681a92}
\pessHexLine{aa045311992b006392ad1c6880e794cca6aa5958766b46c6b4523551968d6080049d562c8ca96929631c486b032b97578404ce801bc906d51ccc86fa5f8eb0ba836d555a14603030cf65b297fc7a3ba3db1cf2b6a745c1a82e36d8accf2e44202c6934251219d3506323a859ab0bc57c4c788bd3e08d6635af573e6d45b8b50bb6c14591a80427b4823cb8ff71e0ad1de1a97afbfa9956d29a135a0c69d8f496}
\pessHexLine{301e9a1089e293fc2d16696d19cbc0da1bf65b67d913e5ac0d19717729a3b7597ccac265640edf5500e23fef2681d9728c99ca96a5e96b09675b9ae0f16695146f7efc5978cb9e21ad301c837fa014cd5d1c1f4071bd311d73600f7ada98fdbfae9a92e80a1ccb3970490fb13b7a68689b7a06da9bd4d24a8872254eab0466bf712e18b8c92fea25e921c556eeaa5b376a40e63860ce0804eb3b3e2bca398994}
\pessHexLine{77d2c34c8e7f326191132c833820e4cf4483c11b82bb55d56b4101b2e146a5afcf4f9feaef3f21c9bc5778696380943aa9fef41c747f46aa9f15401ce57901f4925729b045940b1995592a4ba24f534ad2e6b6f0638d3e51afff2af8fe1c82ef48a3679957bbcbbca3cd53767483cc6399d1236e1db6de76009de3669d36b38240f49db49e8049b2ea745d96729eae039104e27370a343c27d0216ead9e0a978}
\pessHexLine{9e8b088334051e0b13ce25b3168e6f94e6d04ea1ddc098bf2a5048a1385845261732af2b15a88ddaf1d87f4ec7ac2722ecc4931f2005607c3493e5d0412be6138de7e659dbff45cf1abc5590190a87bed5d44879e851a5e7798b0e4695a12d0145cdc454826fdc8a407c8bdd69d8e65b9e27792671dd466e3e246492139062d48ce2eca13810df713b6279d5362818a446ee4440ec7ebce188483dffb122d61d}
\pessHexLine{88971b4405ef5758ccbf8e402d42f728be00eef12a74e8681b7c6d83278f49c1dc0d5da6695d8901da2845263a9e8a990890ae542f745b9821c4e9994654b9557782688f99f1364edc26a9afee4c48230040ad42189bf2baeda2724433eca6f3457c2a897e6da4b84fc27b7a70384fb31a34be376f72b0a9c7bf55d16be0181544c08386fe238cba02de09d3ea0479e9cd8fffa928fae6c73f8a7560d0190b62}
\pessHexLine{b635c90f353f25c136b9f3389a816c3b9279253926b2f61d53fb1d8de577b4d4df3d5c00923f4208cbbe5dbc0b2f8674b3926e1ecdb6cd864791d4679ef70cfc850d7292d0adad41c2e4b02f6717d22b856f9f85ac3317b7943416559a7c8e1984a1c95bcaa192c39927f08797c2c8a340a5d3a4c3aa314536e1647de0ec506a6f8e415c081e4bfd7bb620b5b7d4604dc3e4ba16a97aecdddc74605f537b4bdf}
\pessHexLine{72535326429c44f9b9ecee8e672d6a980888dda42570221d0e616dd5f2c80150f740eb792404e66296c56a92d513fc1f783b496da5e3c8603a006f69a5416881f53971db0dd1da96081ece83c91f9c08ecb30c6d52dfd8272c766f13d0e51db22437f223984d601b91f1034ba553a7ac884471a1e5caef14c8f07a74442bcd0d23d91ef13ab8b54f1ce0629463ec5038dc6f715e9336f09a8ef59860430f925a}
\pessHexLine{a1345ac10ad1bbe05d754ce3dff172031205fc6a92a759eff20f442392468791df3982cc94449b683d60d0dc363e6b4450d7b0e9906b2bb57a5357bd34ecf3e21402b5226ebf1c72a402d34b130459008fcc5bf19668b48b31b6dc0d575dbef9e15fe05cda18a8aa93174dfe42564553e2d956134d14087bbe46dbf1209810e0b6e1b49b679feaa536bebdcca7e0dabedd32370f842546597c75bba0946bfcb0}
\pessHexLine{064ea926184e6f85adec15b6808aa7f702d9de1a8a220d684b4ec8bb8703faa531f3510f83e1c6e18f5c628ee1b349f0d90463ff42fccf7f1b857907e2943267c95c69442a0348ca81ad59a54a69fc41e4587932e6aa00d5c4db068d5680ea64b7a48f3221eddc8fb152b068e3509c582bed59b60f1d063dcb8e7fd0f89a7b36ccaf3eecac808ec1b01f87a6850a9c697155e9f3239e04f5a8540b3da951168f}
\pessHexLine{3da79a2db54713a4ac8a19a15dcc2123e5232a1be616e4314bbf33796cac21650fd5016e5b80157808ec4a72859be6f33caa27f2524ce05fcfde1d3c75b441fa1002d1a1194ca12bbde0290857e6520cc77436767c6595aa24677c5ad2bc2e0badd25a69dc92bfe164347000605953dc8b42cee01e029a295b5f48b86914c35a0b8136581ba19e728e1a81f524948f2822f6feca21b6175709e622e17d55cc9a}
\pessHexLine{2c2a3f87d171f22c5a85e450ac2adf249cdf210a80c3a3397ae6434180742e3ceed175ef81da396b6b72d47ffad916e733aad0b4f3101a08a542c3ba80f31d88cd215a9b017fb1cc941824469135ea4d947e9ee693a2986eeecd12969ceafdd1d1596f81e46c688b96fe198817eaf1271d02423317d8025f83758c2040da56e96b58df3fff09fd9a4315d1d5c5ae9bddd1ff60116b8718a6f4e47655af1ee32b}
\pessHexLine{639a3d4ecbb849c11d008e4ee7299657384394d4e8a0f138e4ea523df9880fb36a86031bb4116115eb85363c64a0f440687979b390651a4f1af24727086292cee774ccc1175c2ccb91314d5a484819828dad662e84ab8e6affa67129f0e3a2aa27d3a2c9679bbbd789efb245fec0e340ec21ee18ed480c20147dbc2a383df33160d4d70a7d551057ef8a72c0b1af6b2358822920770f13fa5c8827805de917ae}
\pessHexLine{30cd67aa2405a63a97b92c4101bd468bbcd5b6a06bd34cab5a71da57591cb2f9459d51728b08c1a589d6c52c305dfd4d305d25f2c0f3a2c3c31572ab4d9f3da2c71efddee8a120f04ec1f9cde5396efcb2a870bfc9ce82df29c8d1b4bef603e791cf668b34c8decae0645239b00e15cbd02ba98d9467720f1325102031600fc8ef01a4273895b525b01967040de4cf79d4cf692cc5674fd1b3754479ec447e40}
\pessHexLine{06a7552267a1fe81253dbb54c17acbb2984adb3ea60e1627af2b4b9ab7edb6c0e941838fa888b509407e3c4f3516ebaaadbe1d0c9eb956e4bada8ca77abb0ea6701e2caa353d48deab857b3b44e4c9c420a4d5d153460085b07641826d01e22a8905e7eb6a6c04acf2ad4f07a9182452bbca49585d2f16c6c53c6559e500bffdeac6ebca0991dd0621c7e5636cac1359ceb300435a139421f0e05470bae542d1}
\pessHexLine{0cadb2b7b0503093f57bb032c425d668621aedd16c46d752c86ab8b4f30d93364e5da660dbe65259166d07a54eb19b7785a7f8fee5bd741deee3cfc336abd7a3105f731f8139a407deebf040c0b08370dfc7561e55462a017c09a6cc15bc37f5e3978d44438e253ed1032f7928ab470112d396813d938d7d1ca15edd03237c1165d909588f601fc8906702c6a5c107841a9c42c017108c2acb06332a7e0b719c}
\pessHexLine{d74f16cbfa7ab38fd247b04a571d61ea765265451de885054b7d8fe58ceddf93663e4fe354e6355f032a512554625e94641267698dba8926170bb211432ee02435ccdd4764e957625a80f185a3166c78b2c98839e7aa998265cf1aaf9843d3b50660c84976347b1f58b9f1456b94be60947af8f3120302833ccad741966295c8128d9a553ac36889d8c7042d3c2f222c4e74f3b6d0ac0b2895d2bf7f89b187ef}
\pessHexLine{98b28432481eefe09e7e4bacc95af3a1f00ee8d777deeac13e55514653895932f1c9dededebd3e3e21f5cae0e9c215f4dd95c3aca1e0745584d7e03c06cd7b9e6d0adddf67385dcc639911e25eff2da810b859aeb55dd43d37be1f024395a9acd099d6f4bdbfff90b1655156aa6ce956c180993b2518c0134ee90202ebe532e4fdf4fa0441a5cc36e6f127e887a2fd45a209f86fe3d29c48abb6dc425d5ed39c}
\pessHexLine{4feb1fd957e40230dff0a21b0ae1385a826537ad60b90fe22caa2a7a598010aff13ad50364193a01abb2c8cf1f00b146aa34a90ac5733ca4e47846a09352bc8ab54cae2bfa21d5bdb50a7ea1f353276945151e519956eab06c96633069faefeefcb265185bd5823260108319ec935d6e41363d42de38ff4a7eaf80bdd478e4208549d993ed26f10fdd68116d4f7adae8ac154d0bba5859c0e1a16fc4811a83fd}
\pessHexLine{993e7a003ef58f38e01187239dc5722206db032e0afab8479ddda132c13eafc800a715aa96b46da1158c5a9d3d66428bfbc2a8eb4e297aabd62b9231aca35ff956cf418d5eebe039a7bb295dbeab7cfc7367e8d9957906ebd774b17cc98f2e95094abd98b6fb60693fab3f553e8906f055930108435cd721657e45bf66d16418ece6ff01269730b70aa8b5b17cdd0f04c9a20ddb63e32cbd522327e0c3ce35fc}
\pessHexLine{4b93c879f6120d5cd4915a2d32fe33b6862b00a797420c31c9365672a220801620a23e7ba9d0e3431fd64ea624a93af5533c8ad60a68a23bcd41fd1657133dec07f8a22008af88cc26deaf3ab3ae369de944b73cdf3b8434b69de8ec321adad5db0f339d5e90840ec68c2aa1c0fbabde6ac5a96e2a60c49ea51bc9ab44f19d8e0defea1caa1a55f015c8650177c1032d5349ca3a7b6d34ce3a983ef564cfd2bd}
\pessHexLine{57cddeb76f32755e3a17530a8301dbe201c6d05f37023505f1d2c6ea7c1161b5459b038f564f2e4d0d0afb2a8aa6483cb3e01e23ff06f3fe152c84a44aaa65538f9d0ed8100e2a8845bfd1d77222d2ce12316e923ee42676118b29d66ca25b66ddcd4f8e8a05b40613f845f40017cd6428eaa28643a4f6ab2b16132d1911641a24e1810eaa9054e622475b52921c6f0f16d50ce185934a823c908b0958361890}
\pessHexLine{0ae1242bac7c67c4c9793e580549cbad9a257dbc80ba8c6766191e818f6ab06100a730c47820c73268e2bad0582c112fbf53a5622de060ecd4c0e8e823416244803128c086c1c750a5a7b4434c68a0c15f5168722b1e3711e6c0b7cb487a5859a5323db2e15c1f67df5912b33a6fbe5d54d2d70ce6282e90447b12ee6b9e396b4f8ba65b1bd2b7e357fac05350d6e9fe549566dd26a283131c390c728c0283ee}
\pessHexLine{6cdc2439768b8bb47209ffe91331808a26af5d21a51268487f70515ec1913f025b831669f3566f414da7068b56329b304a93158b03fb18ea79db7cf90e0ba3a3045c50ce3354ca262e669cf6a1b2aec0e1f5053a1e76439e6674d95b8799032b2719075dbda4f0511993335feda0cd17295a6ee6c31be153da4c4cdcb115e744ca9114182df79d23aa88ad197223740fa34d21a8ee8e05026a0ef4a86d5f55db}
\pessHexLine{1c74a6278b628612b84643c28150bdf9c73f22903d13cc5651362b0aed8c38a6d7ac64d9cbb7b29a76d0d80a2183b9643d9191cf87f1588d5551990e09d54b6d1939183866e68e456daf94fddd9a87cc96cc677a91f870c07baa56c9ceb37aa0f081facd8e3f1b20ae7961384489beadd7acfa2b75da6aef4d55ac4306a75b19ecec33df22725b63d435bcb8e8c61461ece2577529a989b7410abb0893ec8b7e}
\pessHexLine{21dd8ae891c3dc63188a549868f965253adb65dafba7a8cda3ecde5d0188b1720b0492a9b121bca5bbd906fdbddbeeda0e28e38692cd6522ac688972f9099aa26e41ca4e2031f4eb801456f138abe675b01ba403fcea8ab2097579002faef2372611b6dd68f479e314d9e88b16ef70027a0a721c69f6344a3337afdfde87eba946b205c20dbc60f6e87909ea95f37c2a65c10b0b041ff0364971ec3b652ea75d}
\pessHexLine{1e0c08db33bb9648efbdb3a6b5231fbf024b4e67fb35f9c0b0e1918c89337a49bb7278c3c5d05d6ea6283d52aeda25bb425fd9602ac5d47f51ca11c1db0f5fe51462256b5300cd76840245a16c7298c1c966934ead994d9d4493a3545c4808221ba10391fc4e5641f2adfacc879d714dcc0d8eed95619baca8985f03602afdcee2a1217e2064da612d747563c382afe21274f96abde99658b55ec0b0b72c825c}
\pessHexLine{bbc7faf6a5907a01be0ec1380ad91859795fb9e3da0a77f4153aae4db5a2bdc69b4b1ea9b4b11bc540e6d1f58e0e13b3fd7e28b617e7f4dd90198bb563083ac5a980436ff58ed195060764ca0fe9241137af0d61dd8e91f02e743c1bf320172440c7daab176f7ef8777131262b1036110bd11ea3d5062e420bc7f8f327cda2daac32c37082e15e70ea7762e080a0f1e9fa900c74345bc14650a5a0c00181a274}
\pessHexLine{e0f09cd236016b9480a8366fb2ec1b2a6fb00b4da2b3b7c54acfb105aece6f279c357fab784ea7a6c92576dc899e8cda956c1854b159283bff561157fb467d2e462281f3a29e9cd7acfc13badbc1f22e0e9214449d3fea524dcd40920b711ef0aebd1bdc6b3778f2bed5312be30c70f3473729da80ecd520e9f97a974aab7dcb59b5db648bf895292adc9280d83d85b7e773f2eeb8996669ccc969eeae12784a}
\pessHexLine{d06e24a6c96fa72f0a95187a69f27a14cde7c0d5951ecf69b7b268ce13aaea54c59cc8833dc59c8304b9dc91244656de1707f0c7d31174551e082d269dacdb38283b98ce354377ae4770006f817c4fe3b7df1d7397a96007f406fb297ee9c970d2fb49b9a52460dba6d06c439945afbbe73a98ecc309b4136c2bf734bb9ddb2b8f140d6a959297e0cf0b53104a95ba171bf71a28bb5173752465622e6e75a921}
\pessHexLine{31576f10018e3d0ca0717fdf20a21466b784c192d9a630ef5d71c4df14fee81004e6f34d0d9315de3109245580317616671d1e82ad3cf355778b543acaa4b4fe96aa26604136b41d4fc64e33f961a6ab6907c2466e48a9d53888d9e6459080786ab2d3d4812256a0b23bc48dc34bdb79390ebcdd6ba16e07fe964bb5aec8a8be9d9e233be2b6732fa560d45e40c3ac8dd25257be605075232c3d824c15a35861}
\pessHexLine{a3d596c93bfae7cb7cd9d4d52d35f2cea579e8817c6217706c918224a33e3875dce40907cd02d169d54134ded0cd97aa7622e87d452506677de29f89a1d362efa564b1b72e65a77a8d3db10fd2fc639b846af3ac7ca53f50bf3112c3753c1df893366bec0d2846b3679868b0fe6ca129dde0fda529baed0eca3023ba64f7f60e898b7d26cfe657846ed88fbe6f4f743768e31a72ebcd0eb0a635036c14ba15b3}
\pessHexLine{debb8426445c2db3d454b84ff01b9776f55a1ccb257e1f53f9375459996181e7b5fe828fe4afc1ab8fc0eb1a4cb0ba86bedd8337ecdecf8663e3e0ed2353bede97b1e7380f19479212f797fc618fdb943899b2a4fb1b4549c3c5c34e7952a784980d86f23dd521b865c66f5762bcb58021d1577092920d0c78343509cb282d83e498feaba280562e15e1a10f8e1ba352ebc624ab288f079d697d934aa7f56095}
\pessHexLine{132035ddf453b93c9a408fe38fc7089c39dcc77011ada1636d7ed1067e6cd5a95606abf882dd5d3a37ed63abb8e3223f2f1f95e7e2a499d6d74bc954ea2688bff04776084081b1be93d18d0231a274f10bb975c342bed6cbd2050bc3150a56f89ca3e5443e6205ebe6ffa989ce20d582e4da8ed29c75861eb4d87fdd13c222e45bac370c6d69550f0dac5b1f7c385f9aa5be3ed355e7a7baaa1c1d712d9566ba}
\pessHexLine{de178452569c53752b3bec58754b28a8325875ef925f8eb0045d92ec53fe791e2d70a5f326371f43e30ef3742db122669a0d7e1050276fde8bbcfb7eda56d9e2df6eb145f8d996d6542bc1e368893a0efffe097d117916f2f70f3d2d047d4190affa749349d1f5e82dacd162a4dc1b34bde2d7dc3d53f7bcd16470a2effa3ada20ca4147c1d88a1054e1d9d62f416281330869731517151c07712a569d193844}
\pessHexLine{78b380ce53d57ed08e596454c1bb3801865b9a38511c2df142c14c478666e6aa583faf50f21dff7e87eafd7d145ae9c0db5fbcf5d9ae61f4c0a2523bffc927f79c30d36feedd65b82684737b005eeffd5feffdbff9f8150b491469e68b37edc7350eee399fd7d85a3c73d314e5d62ff7f046b61f4278dbefadb79f7bb2ca83122e08aa9a294569025dfcdbfebd10ed8dd4d64450d9d2cd5a1407cd9b486b5bba}
\pessHexLine{317e89863f45ab2719fea6c6b68fdb1006fa3b1b377fbc81ba07269c447fa787030bb59672b80124fee9fb0b89fe17504b0304140000000800000021004b3002bd9b0b00007126000028000000416e616c797369732f515241434d50726570617265644e6174697665526561646f75742e6c65616ecd5a4b6fdcc811bef35774900be98ce8c70601e25d6d6079adddc3f825d996b1c698e8219b62db247b864d}
\pessHexLine{ce4872020441b0706e498020a7602f0192fc82dc937fa25f92aa7e90cd21471a7973583fe6c1eeaaaeaec757d5d5c38b85a86af2a0a4f9b9e4327c7ef4e0e1e367155bd08a254f9a82553cf6b89ef4ecd1f171f8bca165dd148f19950d4c7928f29c4b2ecade2443784c8b45ceaa23264553c54c7adeedbd9f783f254f68cd578c148607a9184d44531391923a63646196df4b695c8b8ac89ad6ccf35ec0103b}
\pessHexLine{834784972b564946ea8a96321555416251144dcd2459f33a534cd29c9e1251d13867132205e135896949e6cc2bc40ad6a469cd2a8202f294c720902843824bb452955aca392f69754e1619956c8fc99a176ab217f32a6e802b2c56c20e1639851dc2375a931448f21129618812bda9bd7a2d482ea4f47849d88a95356c5bcce99ce7bc3ed79200cd9a5689c3a09120572dac865a6e844b4fe2235054e8edddf6}
\pessHexLine{bc92164c2e40246335d7ac9e271620b38ce12d2107fcf4e98201a5a8a41e30267ee0eac63ed43c7a8f1e9dc1c6e5a3331637eee36f68420b10bfc7535bde384f81bbfe8a95921df0124416259871d1d4749e332259acd4ecad68c5d5930f4b729f5cfefe2fbf216f9eb06f5925c872463e9cc0c317e70b064f0f7959c3277232f3bc84a5d6ad9e1fbe80392f4b5ea31dfd13f09043748e253909c8fd7d029bac}
\pessHexLine{a72cadade561bee72d2abe0265a2750548eaf08ae86291039f15303d46cfdc601910ff1d0c1d0891071e813ffe7bf8faed639190258ca5768cf86bf88822a8598eb02be2fbfebbc9fb609206937540f6ad2be1a09f3625a9c9fe97765a6da605e43dee667e0eecaa3579d3319cb45bd4b24f9c9dea27b3ad1b8e94df5fb55b2dbe9a7698f3850e3cdfdd0eeec0f9ee6fcc5d05addcb0377656930bdc420c9324}
\pessHexLine{b9d0117df9fd3ff53f50cbe5f7ff9aa4f8b286179899b39a1cba16b6ba06aec6ed60d9d0e8f010a088b3ca4c36e432e71029305f2bd79a6b44cb46b9ed162603cf183e990191de4daa76035f7f0d819b835e61812acdd583ba6af0bbd2664601783290c31f0ab4a9bd563e64a01d619fecb53bd2ecb5d4d94c7dd420eac7a23cad0e81bf7f18d662ca4b46ab47cb86afc2822ea2929d6ab5805f05a13c2f8a31}
\pessHexLine{1f497308d328ce6879caa239850c423ebc1e46e4eb192ce298e83578bf249d4fbdb66ea413c591e68b3432c057e5428740d31b96aeebe0fe7ac3115b4ec8f0c96108e02959b56232824450e5743133e4b86dd9cc213cf043d1e410169be1a0d246d44b1bd7420160561be5a8ee7e6c282bbedb08119cb73243dd1e7999340a15617eeb481788848e1fc9268e619c67d699141834e584a8179e81566ab6b0afbd}
\pessHexLine{389f8c9ad441078455ed5a3be15f8771766a179b3adc01b4ba207bdf39b146709d828fb488278c9f66e0148555e95522540ee6e2f4bfe9152f3ffe8958e926ea9b1270b2353f85098b45c212b378013ea8b6bf421304a41a06c588cc11a4368ca74f105d59f00eb9fcc3df479551802055eb1f4d998a3c199be8d9a8878894ac0e655358a1d008ef488466181f5ceb41b582f6a6dd9415812f01a84817746c15}
\pessHexLine{81ce76209a32911b3466dd8844db341b598fd555d36e3a8542a4cbc2e4f2bb3fbbf9394316f7c82d18790befa8eb7bf0a9b0ea4762963ca65262ec4a9e34ec915a1b0782cd78bead59284aed7015445daa2683ad54b9b8dd940cb3c29d8d44de2d09f854ccaeb3b4ce1e399634f78d18fed0f13b7df402c14afa5e496ac8097928b0943f0b4b28438f97fd3d0f823730dbd0cad87754311a7b8e7ed5d2be5bee}
\pessHexLine{b8e1a6f959dd40b6803307112554636f1cd74df84abb9c2ed49c1195f1da8c08b90990135cbff5ebded4a2b80197b5e162ecd2ed6853ce61b53026b966ae52369a71d61a95a3730f01020cbce161fe366db716fd54c4eb8c7bad61fb32fde0953783c35655668d2f3eff5269dad30a8f94fa406136bd6f58172b10e0e49bc74dc9113ff4b7364f0501520f5c206718885edf877ed81a0378d66bb8087c9dde34}
\pessHexLine{4264344f113fe16f56b869f40104153d652e62c2920d9c54b7c2e6b49db9259f1a37bbfcf8d18a5e61dd40a6932d18a72a1bb3ac2d6f2a8ceb69576b199ca75ade21ceef2ab546f72dd06f61ffd6f2ad81fcb72de09b95b5427b58a7970eda43ce20194c6f80ffd6208555c874e8e30650fa12f5c83f191bfe1f461b60c115bc77ca81a34b39e9647ad3e80740faee8f1b203b219f1ea7c8175844952a579078}
\pessHexLine{0cc23562e03c08637c13a9296d342104a73f3f270b21396881d7e7c18d60e68ad3488725a3e552012b2b8d65c56ea52b62d04e3596f636df38fcd60a074f724ec23767586b54edc970703511b6c4116c9b9ce08713dd4970824e9d8fa3def95815218e97383d0593897b1595b569a60e3f37acb4b6140d57960cd7a48c99ebc0fddad848e45413e0df11ee176b282927fa68369a4d90f526c21a00d9ddc45d3e}
\pessHexLine{18337607672b4432652b5a26a2e0172c3986532993d21e6aa7e36716cb62406774b54328f7f4b7c5a1676e5ad44dea295ddf54077e86b350f1b0ab7d72d79e2670c21df2059962a6547c9f2e749fc002095967ac42e05eebc010a88d82d671061fcdc11e8ff28018aa457497ec91ab546da64b5180ea9060dbac75ef902506583ab6ba0176edd3b2991beab0585466a8d3b4e3513333a83d716050c436e4afca}
\pessHexLine{9415be4c377761188c39488f37c2ab3d608f9f60235d3f5d713257f5523082c9eb0e0595b26cc8625b4b2d23946d679f938a97a76eb7fa2579356c84bd9c759f5fcdf03e648f4c054dd49545850762969058b014e09c23c081de109698ba6720aab6cbe99ce1ed02492bb66c58199f7baad31f9227a2bd7458ee75b7065c9205abf0233007ba3ac3275d233f247bb77540e86b9b43cb174a2d6cdaa9a2a96d60}
\pessHexLine{cfe1d12bf79176fb9c54fd2aeb1985454f38d87d8d87475ab1f019e51572e0b56c83e8409793868b1377dfe05e97e4bf7fd5d965341c75118a1ddc14cd33b224b86d25ce948a2999139412973754f1162ac9b009c612750552370953840724357439f063aaef02c80e709ee72c99ea67b1ce4917e870bee513c5d8af353cc845102ae32877c30375048a0f5003ed5584af5708f14284f88e84479011c0c2e721}
\pessHexLine{3c299ada34209d09a0b61593a1f6197f646f712684541b828ac6a81db4c4cae45077e39d34b1e10f9102bb1f93536881067eeb9a1a54bed2458702eacdbcb3416a128d6954874814d9867132219da2942e6657e8ca5e6afe88d4b579d1b49be2cca4a74dbd68eac18cae5505d58dc233d5dc437c89d5c530c28f8d03802c5128242b44d2e48d54754c8b3f46b40364ed2fdb5a03df9ccb9c63d5d37fa8af5f43}
\pessHexLine{500e3bd3146d0b2f18f4ed7142b4a2394f1cc6ce35e258ffcf95663976b58623936ba4821a058ee8b25798fbdbeed0c31a267f6509a2b96a90827784774da660c929400c20b9d261ef66ba70ee54edd534260f941ed9de4e684dbd8a9d720967068937cc6018fc57c64d85f7dda28c195e519bdd4dec15799ef7afc9759e92ca6a5b5ab3b190352aba1c51b59fa10196ad9a4beb9808ac2acbf614df0ea5dae3}
\pessHexLine{3b423577cb2f0d94261da36b365b1b28cc5e5e1bfb75078fa23dd96e901f6780d5a1deb7f2784bba041a25ebe5c77f18d26d422acb7d0d91fa1034ea52c20e7f71e7ce2fc125fd7bb7ca9fdd0bde7ee6b01b91034a0ac8f050049cf0a4ce800fb2f839923a974778eed02bb4272dac78f5645ce7ee4e1a85e2062deb6b9386502fa1a23254b1eef8e36dedceaa8ecccf2cb46013f2ab08ffeb9bddfffcdb46cc}
\pessHexLine{6e1ad411d3ead1a459db990059c2a2c9b1f2d46f90679596d5c842ac7144bf610686dc0c95e8290dc8672a4d823083bb0fadfc650360083edfe8d324d1743a648ff40f4354bceabd6cfb7108ac87937abf3af1dca856955b5b25b63f8ed12a198b4603dcb681f6a3c943838353ef50d51d9faeeedf8db6eaaece5537eddb5dfeeeb74edb0abef5fbd8fee000d943ae60a7fc3a6dd901437fbce21a5099fa3103}
\pessHexLine{fa6c1a84e618e9eba313c8198cdd23e1e1795b9532e81a6d345f37361681bef455cd30bf8213795023e1ffb1df1efd0f504b0304140000000800000021009d8e8053d60600005518000026000000416e616c797369732f515241434d50726570617265644e6174697665546f74616c2e6c65616eed584b6fdc3610beeb574cd143a5d85e3f9abe52b8803789eba24ee2d86e0d247005aec45db1914499a46c6f}
\pessHexLine{8bde8aa23db6408fbdf5d87beff929fe259d21a97d6ad7b19314285003c64ad4706638f3cdc7214551496560a764f9500bdd797ab873ffd181e215533c3d947599f2f4581a96076299e46366c4393fe42c95b50902cd4d2c2b23640905bb3ce4c9035e990c3eded8d898f9b6c799323dce8c86cd0f36e82f08d6d7de09de05a712fa020d82729a419460320e86f572bea63947efa0f23e80664595731504c728}
\pessHexLine{92334de2e75c699457acd47da90a101a7555394b50be37b4ca78218ca157b4a48650654cf3a0e04cd78a17bc34801381a3a221a09a5416e23b94ce58de5fb37e00f9b18a6a074ca539d71a641f2e328eba55207061240a2ff85003ba893e7dcb135a5a27585b0f8292155c57e80f1c3c3c3a9a8e6a10c88a97a013fc49a12b064f2aae98914abb0f4f6b569abad8c1658bbe48980dea035e6ade15fe61271f48}
\pessHexLine{254c56ecb38b9991635671a7e744e0b22eeeb30acd1c887369a6468e69917a6a688fe5e738f448a675ce5417c3926468005723cb441655dd0426219782e09c296147be3f837b70f5e3ef3fc0f3c7fc195712ce4ec75fc39cf70d2831c80c8aed0bcc20ca4610a639a4cacd8c8220e57d281de01c400fb83ac21c4048d3fc180d6898506875a0aeaed5f34744163026e11387c5f019ae06ce221cdf0e00271ae0}
\pessHexLine{798e2f564727e7e50011bce294f9572fc7480af3ebac9df9d15e33eacc37c3a5d5792115d64c814bbed08d8d880c3652aa4dca6a9a1453561915c78ec1e8d1c3dc92714d601a793529afae95d7b256884c9c63716989c081d362add357fcace66532c418f46869e837fa84664274726533f27a2a52d167094217a7274253c4c7cba8e97359175c8964774a6548217820065446958fd2f4988f49788068560ea3}
\pessHexLine{bbd690eef4ac44045dbf0eb49631a494acc4dc170c0bb5866dd824e3bd217e04a8cbbecc53a8ed8bba80e7b34ec534edd47ee69768e6bab858f9d9e0d8e9e0d641e98d4794e09241b80b919c528d9c0bb2cc87f01cc74e3f055920c944d112052e91d76a98c88faba423cb9db6203cd776297a88851ac28661b1f821dc15a51956bc9320db4178822ef81ca0568ceca4705c490d31562c52a144326dadda18a9}
\pessHexLine{1549f646b56b0310164cbdc00157b870f5d36fd09532c702769faf7efe15d42a883e584145648ffea969ce9883bf816ed4b9e07624d4182f505472b88b6c44b00e5b70f5cb9f3e010b2cb472d34dec8c10f93f0bfd8b2cb44f9f5f11eaf354e29d747c62f1f1dfa7862463e5802faa24c5b5486b7e6221ec4aced3e593da600bf0e6093cc21cb910cdd423c481e3eb299f1cb3105b3bae7675197b273defdcc4}
\pessHexLine{49b7c857709470b1df468536802d1d8ca35f046c86b54415408b9a2879f427a306080b83be4c96ff544b633d5cd2d6608f9bdacf0617611f2a26143dcc15207a9211e72e261e7cddf4880bfb3576e6b0fd19bc3af92dd8167c289a6de11601711e8d82f27afb449399f6f8bcd9bde2b6b646fb852d81295dabadc15db540887db5b850b78d9d7a6a7c4a16de18641af2dcb394dee1971532545cc852b6ef9d1e}
\pessHexLine{0a73e65efe8d0547d11cd37151e73ead234c5ed3552066bdfcdb6b1922d8f6364665126eae6f3500bdf3760c8fdb5ab4ca2f0d389256a21c8cb9bd09ff4405b73be36ae5f52361d91a98813d8f57cad9ea040cea3c4e64a9cd692394d3b91c0fac7eb3da3b9d384f86e9e253e10e9eea8bcadc925333d29cb6cc5946b627c2947401602b606565d4175bee75d713e9214fa4bd4c08cfee6d639733194340ab37}
\pessHexLine{a484052cea171f6b7a7d0d16bd3e0ce1e5101fdb57ee74f4182979f9d7014bd1337b09d1912841373b4732af5dec2627224d870a037b398c4634dd9edbf918dae8a43e3ee8fe2c20512776691bad3969c2d59e9918e7022ee6ba90d7496243f12671e7622048e36e5dda6b95ce17a3d62e1cf7fdd4c009b544cc1f049ae464f67c0177672dce103779f6d5d7283829b20833b85dd0468b5fb7e09b65db413405}
\pessHexLine{a48c1e37edbc6ea36a1787c2879714d00325fb22e748142ebc6e74171b2ec1550779c3882a178930585a85bb99fa92b7941941ca599cb2f4794d5aefe196e21cbff3d6ec8e20bdf5c9478d2bebb0b945d7a3d6f80841b7c7fc88fdddbe680f5cfe369788b369b21a4b0be805f18658b210a1ec6362bb8059c2acb8708d8f41eeb296ae7116f7728b380cc244e6b93b8e4d22791eaff3fd4dcccf16ebb5eedb7d}
\pessHexLine{c43b38f2f73d72354cc5799cf3987e643f2e6559f241ec1465f690544a55d0798140b831899aad28ead84be539cdf6884c9b182aa69fb162eb265a5eaaf87d44c28777c70d4d42ea6659aab78ca56eba7f8c6ebddac046f74333fb6fa657b304f7605ea6f4df766dfd0f504b03041400000008000000210055a45c05880f00008133000022000000416e616c797369732f515241434d50726570617265644e75}
\pessHexLine{6d657269632e6c65616edd5b5b6fdcd6117ee7af38455f487bb5b694a008ec6c00cbb0ea00b6e34b2c013114e62c7976c988e4d9e56557da3480630441fad61668fa540428fad0fe00a37d6edffd23f44b3a33e74272c9d54a8e91160d90884b9e333367aedf0c99389dc9bc6477329e9c1571317cf2f4cedd878f7331e3b908ef9d8aa02a639939b15a763f2e4a99c7014f86477116cae5010fe046f18897f1}
\pessHexLine{4238ce8d9d5f38bf644f659585226445ca9344e43b135ac4029902d5b89019e359c812c943c7f934122cab520144592112412b3301bb3359b22092b210ac8445054f058b783261bc60e2144836080e9d4fb2e48cd6e5a2a89232cea66c92f0e914c590551e08225ab052b2b160410264870c992b52288cc81db82c18c84784f429904b224ee1af984ce22016593960cbb88c6ab1ace0b9a80a113a13b8ac32dc}
\pessHexLine{589124b890444ff858244367e786e364b0b1987110ecf1bd67cfda7a771c3913192b02f813b2fd78fac94ce41c15ad1e3ca9785656e91d102c0691389ac8dc54345ab7ee9d06a228ac31cded67252fc54351a2eaf5adfb3ce429cf43c5e63107b6cacef779b21045f3ce5311c885c8cf9af79e099e07d1dd380faab884234aad033e4e504901b992b3009bd19dafe6ec163bfff68f5fb3178fc46722976c7edc}
\pessHexLine{78fa9c1db22358f1e9d94cc09283382be18a3d3faeaf0f1bd747c7a0b6342e1bc4589c39a07b998b54db48847e90c433e6262c07d29f3d94219bb3f3effed03cc65df22b317ccce3dc7318fce3ee93a47ff6983b696f3bfff615dc5cc1cdfb68e0b9c76ed18ebbca6b8699ccd36773e6f69037129119cb2a140c85da6713b6f2d8f96fffca76d90df63ebb3562e333a05965139984ec328460758197f0f75fff}
\pessHexLine{30c102c7f6b534be7a80bf7c083ec709c5c444e127550916632e87233da723aad3c229c770ebb0794be9e6d2aa040a31c417d9dcab75aaa82ce0177924739526d9bfffc48e3cafbe7d04317700310d8f8ee0f608f625a2047581867a58f2d92c97a70f20b0196763d22db2875d2aa291e455aca2e59c54195bb1d147cc6d7b546dbb6199f3ac80c39e590d7b7a730f3f9de260bbc7168e33cbe3059ed6b86d1c}
\pessHexLine{0a9ef893388b8be87246616e60bdd1baa8621fe193f3ef5fae061dff0cacd30181a26dcf7d2913b8bbb4a638325e6e351930a00d6726713fced08350e94b8f8d682138a44a4ba0f454f0a2cac593834f990bea48213f505a722175833d0b3c81ccca5c42f1081f506256f4ddb180cc2a90b207ffb0a58d0d308a382dd90a2ef3257b61c41a30c88fe50331297df086e4ec189e477c01c9b84862c8bcb794394b}
\pessHexLine{34272c105948fed5730ab71cac867bc073045ce18a9dbffc0babc5b18258514aa51f5e40d68c4ae054c2a60f6f7fc40a28a5ec45cd6dc06a6e03aba581263e80cd039656890f674a8ff5f994f8f82b887836059dba8deaf43c8b4b0e8959d904dc513e8833c8ccf7e655bc403376e58783ad86bb70385f7348f9cc2f802df250f9c3c8c07c585467e9178f6426d2597906b918ebff0e15d582dc844f4a301d69}
\pessHexLine{de54415b290d02c082cc33c5032af8cc54402a97b928790ca1843be1c9229655018ba0ec40d9c3ca3eaf70313c93633e8e215ecf76b88d5b91e7321f386201a58cea35f0e139e4801cb5838ecf937885646620139657b694f90915e521831a6d6250674688431d8d60369fa8ff3c69f2cdeb56a66cc5a11be1cf94170538e688a23742990e007f60540d3fcebec4c20b4ecff1d9b8ffd9d8648827f07c4e8940}
\pessHexLine{d7d5610078008e78ad7de310893d3f446aed759dad878634e6fb9bec43b68f5b0f30f81430799ccb499c88a1a05fe6ee01a0b658e4c314d11c983400e3626248c7e0cca1765a5d9491e7be6123880dde7af39ab41160d6eb51f69d20a8282335cb036ed2848a840727b0f53d383b9800293e05f30f8b39206177efdabe67d22040a613113e44234c2881b46b698bfe7e5f7ad9d14992c2a0b1ab6fb1a7cfc63e}
\pessHexLine{677b0010dcf7f640be7dcfa6a0b7ab89b8abdab06b268bfa1050e3f4f2052ea7187f4a899b04b6193603cd5d550da3fe2a5135533d53195422de7fd162306815cb635a9b4f122b11228ccb287893188b8d6234a86e1382fce39676933992c39471841747c8196a601c56e21e24ad525527bfce1a50a6cabc125eb7dcac6a915e3449d88a914125590c14ff418b8b5f5469a330562973bf0496bae89f58eec6d9}
\pessHexLine{2134cebfff3d43c87bd4c511ee660bee6c56aba729036dd7fd7270e20de89c831596798320d65935e9b3e636e0d4a4df7ad6d49d299e171c67338f6b08046ce06ee4a7d61170f0d7dde6fcbbdfb1a21afb90e2d639ab7bb80072290417a64134d4c0a0a9482e2f14dc30dd65935ca62c5a2a1401c51a6ddd10222e858f920ec8f6eb08a9e10a2debd76e71159ded58336fb64f6d6f2a6a140227ad10e8187bb3}
\pessHexLine{85f19c3ee119cbaf46822a8b61213288c9b59e3e321d31ec18c619208e42e88aa4175b02a7b87a9b9476f559ffea4577b532031658e69eee9ca1310f80d90efc97881cb481dd90205b35267cd6f06ea545bb13c9a85b4853a5a7a572c568601431c415fe0cf178be10a1f118bf8d3df197a9f4e03afe18dca4f69f722d779042c8d1d62cd7be3782da5ddb4f910af04e5fef9449eabd66882e4d75010483b884}
\pessHexLine{8a0c8d5da0fc03f400c0a10bfa8937dc6b10af3611a76ec4afe164a30082f1a2c0904135503856bd8751e1570d54c82e36af51ed0f814b5d9a50521bf09027562297b5825706f76d0891adba5e57b6aa1e4812bb0e5b39a05944c63e0fc3ba1be8338645c984a7732824d6269c01f0dc6619a7ee1fccec4d4f0eb15950c33e42e90100f9b160386ad33d4620239163c5ccf5546a48834503e02114f2a9507d44}
\pessHexLine{b994aa33286c398234881ce069060426d8a1148c8f252002b88743c18a27cc424f6a6e86ec91809e42f53780a9e294db515fcaa799f2990ca5c5069f3cd409e3c944c949ed8d8a5025d6143a19483802fcac549d1272c1d64604718160bdbf23310d93dfe881fe27bb928df31d978019ad5dd05a0dbf7f42172392c40a1aa91fef136a866bbc5540dbb7deb91cd2823d40d5b8c8f412796ea36c0131d4c58ab8}
\pessHexLine{c9ddbdf1abf74d2ff239b1bfbeebfdff7454bfae900ae000ada26bef8ccf7fa56773231b54b0b2db485d60520d82dc5df3e806db25b9759686c49cf3a908357cbfb0ff01dcabba8036e40f649228d94851353036917e97cfa09eb7fda1ddfd9197e29dcb743b7a8fc9b8b0eb8a5d9b26a0b3e4b6fd0bbd3c3a1be771b879b8cbec9c359e283dad548256875b419416c2305dd55d27605013b1fa2162e0bac8e9}
\pessHexLine{29ba7ed6125557735ecf0f7da45357dc6a06fe48d4dbedbe26d61dd96f67a7aaa96b19d26849f1011cd73f63f63d78b2d063665fcc0d2e0f6436cdefe453050852e5a2a8c11485f2a0fff3ec51b48b90bceeeede0718d36be95047281d6bfdc4c6c38875632896c825564472b525341da6e6eb324f89c4ca703093854e603f3d9d588d9346fd5482ca7801aa559dd24d13b01f1a6dbdab4c393e63499cf11cfc}
\pessHexLine{b7562fd8405038436fd670ece6343d2ad42c9e01be526bc1dba9bda755dae547a6e1b73d913584daa4e368d47d62b340db15eb757497ba21d364228a272fd2230bb02dcee1410ebf39cec6398a9618e7aaf4e83780d53022476ac2adefd1714666e8ad64c5461376468d56132136105da8d1b0aba365471f0e712aa01b2cf23a637616d259fb7afbcd24b542cd824de9c66418c3c4649e9b9e7e0182dadaed8e}
\pessHexLine{626a55696af5ec5faba156801a6343b930a0050a3914a00feafa937954a446eb75296b9cd8b47133b954d383475c8d0d706a3f30b755e36bdffc1913e4e7afbe41b22f7fd8a2695d273c0f969a4af941a75036c4520ee66ab2f406d24f0466379dc19aab8a393cf38bf9f9ab97a00e125266999862cec3f769903162407a108e9e37d45e86e756622ae2c57ca0357adc93824d9ddb96f9a945386eeae7d545fa}
\pessHexLine{3164ad2b5e513d6f7bf0e641cdc0c0468bd1c736599b0173b5132aa7ec8cbfd7d7624f135999f5545497be0b5eaeac4107406aaaa634bb495d594c3b49f8cfbc81ad719eb5237df8a10cb92935f45b8eba881184751290f43e9c7b93ae1445ecb97b1f2b9d209bda0dcc7b3dcc8403edcdd0f20f8c25e1fa58f345d9de92b3095ee47d5df3dd44caacbdcc293429e56ed5185dd95ef330b43f08d3f85bf5b721}
\pessHexLine{db6c93b8df4549c7cd816743bb6c837afd8e65307b1655101c932b53b6a49ca0971804a016ead06d7e008029fd66b3b902e7f2d0a9ea144398d5349b9d7ad5d39468975c4bffeba99086cc8d2ca1c20ec5042ba93f93b22fede858d9b30226f2ed01a381fb0d7121db46536d41f59e23a2021cadbc5a293427b9b589dc0d483f6bdc2eeea6fae4d82cc600819cdf26a9e673bed754a64a5c9695afbe52db0482}
\pessHexLine{11f6da399a1ddf08fd2a26201caacdafa5bd449ba83b1fd5a2a81eb54fea4ee3d81a2cf808c8d1cca47645858f0b9954f88e40fab948b89ac174c54367ec10a7d94b97038d5f880f3abba7c67e77d1f182b2f5e99d1affd1477b787b8c5176a6666762c1938a3e8963cb08fd54a471098d9243f5c4bccc0f4195b9a83f188088fca23155687dbd38cce88f8f84c5176a8008f02e8c71c804a7a5af1562fc3630}
\pessHexLine{2eeacf730afbf50248ad3f64c1cfffca88974efd09a1fd38a335c65307f275096c8df0be4a9986835feb411d84a99a0d413fd79aece5f134328fb2ee846fd3206dadd719cbd367f8eecfbc72548c2010f63c86bcedac66fcd6e4324d8e04b6f468e495521c675e6b5e86c33837bd9e79eb633cbcb7fe5d1e0dc376f5e06adb3872cb27679d91a4eebf68ce81c9e36aaab37bc797dbdbd293ddacd33d9cddde9a}
\pessHexLine{e18df7ae6954696f276beff1b59b0fc3788a486a760949f32b91e80afcee4785e8d8ce3beddcc9552cd9b71bf2d652fda491a0dba36a42bd33af9e14d6a3c08b4b417b52b847ed63dd72a88e1e19a343a999521433ccc680baf5740e67fbd46ceed5279ed9a24c937ff8cf686b77133670d79bd780b78e9d26a2dadc8fbe798d90a41e0a6b18a7e801a9e3db8d96a8b5eb1b259bc658eb951e76da775d9c55f4}
\pessHexLine{5ea68185e404af6426b6833733475a5bd75088fd9a122750bbe6fdc3f55d3c884cc594d7f3a2d91507d19d57a46f5e17f39ac668fb36ab0f85102f33346899a9f1da187937e150182fa899159052b1b16d77b2dd615971e1bcbe7354bc416ba861ce4b341ab5cf2df2648b5a010a27223da789d7b5bb631eb3df31ba751dc5ab3d92e0fcc7bfa9840789eee6f98f7faf51fbfafb1ab7aed07afb880a59dae844}
\pessHexLine{5a1f49757767dddd597bb7d57d56bf92ddf24ef072a9c6f4d80bfc5c8a1a6d6558481554815d10f9fc877f3217fda411380a83a0014268b943a16cdd0c7fec756e6bbfd7b59f5eafe13a72457037fc4ac97823be6ebead8f163dd115bb5e0b27374fb78a021063cdf728ddc54a08956afad4522e256279fc1f1f36d4ccde2a48484d611c74ee68e638220bf1dfbeffd5e33f504b030414000000080000002100}
\pessHexLine{514d27cc6f0b0000e626000028000000416e616c797369732f515241434d5072657061726564506164646564466f75726965722e6c65616ec55add6edcc615bee7534caeca0da8b52da0374a3680adc87050c75624ab6e63ac891139bb9c86e47087c3d5ca6d80a0088af4aebd68d3bb004581b64fd0fbe64df4243de7ccf06f97d48f6bb7b66c2d873367ce9cf39ddf5999154a1bf630e7e96529cbe917270f}
\pessHexLine{0f3f3fd6a2e05ac467b95c289d1d6d445419a9724f5e37fbb1d2175cc7cf60054fe51b4e2bbc7b7b1fb0c7559ab282c7b18899cc8bcab0b2e09160409c9944b0c251c00124c11eab4a4b012f35cf4b6461caf6ee7939cf845d787c747adadfdcf3542172f645c57353650fb322950b19110ff5a09dda1b3a4c05cf0fa58e2a697a048e89d9e6e0f5f029f01509b7a01e7cc2639e01d796c0312f847e29f3585d}
\pessHexLine{9c8848ad85beec8e1d695e565a340413b9303d06ca087ec5ec915c3e8745dc285d7a5eaef2486520387e9e0a568ac8cab6142654053198f1cd13c1b53917dc94ecc14fefe31fcf2bb45c732358aa229e82ec4bc373909fd58593f223697e2e22e6e7ec805d7dfba709fc7a2c73735908e6bb77390cce3c568f4fd5e26855c935f36180f9fbaff3c9845dfdf00f3b1bdec270e01e8cc2874595b390cd3e617a91}
\pessHexLine{f61eae7ef8a7e7adb99674b25faf2c0f5fb357cfc497422bb69a7b1e3f3fd7624d28722c3fd60005e6af58c65aae672dbbecc7efd9979fab1879cb803778042ea4110fcf452a79ee803d3d114b591a00da0a81bac75e00182bfb8e5d280022cf01b120d014d66a922028b4148c47868935a8eb429a84717d2e01aaa0e9981b1e7829876d02662430891416295f5ae09704e4582c9c0a1c23ccef1cc4af373960}
\pessHexLine{8f944a61600d1f4f0dead1df1102c9008e7800ea6137cc4219a1f037207cabcd1d9134909f6a98b86a0eece33a2d96a836d0fb66fa208027d87733dd6f6106c6acb4c8fa870b23c45cfaceced8971c12f53f70e480ceeedb7aabf584cd807790c1f925108203898d611bf818f15294f53c78fef7bf5809ae8ea93cbd64af7a140364779a2b132e785a8ae04619868e6c40bcdf42e8212f8af432805706103575}
\pessHexLine{cbede8fcb6cc195dfd0f78a3a79a08186aadfe1c9cec5a1c57e7a98cc8159b2a16614e40071401fe1a4f73f5cd9f076783ce6926bc9f3d6874a62fd8ab61e262151434749c80328fb55a0272505ce0752b7297acfb9e4b5d326bbd30e7372c9729221b054bcf91ca011000f8d23099d4af40dcb8fa53b994868e13c864de7a8e422bdc8ba9859380db92d12a70d146cb088006cea364b1e44b0571149408bcc1}
\pessHexLine{6fef5ce6e842c879dc4347422ea80ce008515ac5325f826faa4a080e2e949e7388c176d2965b396e8ffaff712da930eed4303eae607023f0d7a867dca02381cf6b9ec2725f2e1ab30550415404bc398202ccce7e9cb00fc19e3763eea72384f7e382ba521e7643db336e7645ffa5e0120ea84bf08c87902fa4623345989eae2ccdda92c88efa13c08008d161b90ac6cd77fe11a3497995359b15b099e5f8c3ae}
\pessHexLine{9a66ac355bf0b009cf97a299e7e3c41340f41144c7ab6f7f3b6917d1f42e7f599586608ebf0a923ca8c7d4e244f03454b9980fbb6fb75f871fd8b4fe0098b1f2df349b5dfdee0fb80f2f4b150576c72cb36cd658a35f415204b06b0853e6bd9d7a2763b7dda94b8dcc77d1e20ed2d585dcf421fb9510458bd7eaceb66b67bc54fa2b9b470fda6ec57c88effb01626c7f12f80531f2591e0be0a6a40cf853c86c}
\pessHexLine{f2129c6a78aeaa3c2ed96a327d604119208f9389f58a0f3140508a2f369832915cf6c0a9ca8cf2f080c59023c742effde2f909a54a559de892cb861f58eca928aa0a091e0ffcb18c2bc134ca7cca7e86e240eaa07b28391ac718a9b4cac0812341d3a6745ed1a9002827e3253006008f249624905653bebde54c9dd43073dff2a6d5fb719ee0fc1a9bfe78651da0c0ddddd2a71821acc7d9c54b46de617fbacf}
\pessHexLine{aa096d4dcab4c46a9592a226d69356e8406bc7b9432e14bba77e5b100ef34ad4fc0149e3cb0aade74e472772d564c8b5da08beb32cd8dd3be840de0a0ba517a666be1b6b76b80bcd0544f910f71947cbb021d6921a39f1f070359955cd71317c9ce11394bfe6a95818e6fff260d65671d607bafc0d0aa883d96ac2b2895b79882ba1eacc6afbf3a118bd7c898590ddfc992dbbec2a64b88902a21f3e47cf077b}
\pessHexLine{f88710ff66eb4e74e828a90915aec840f0b2d7af5fb3767f8b70c0efc870eb6fadc65d21ba51da7a5d0a197693b36953df005f67f0b335504df00f90ac5cf679d64f7a83440467db39fa483ed2459805c9db7a93116b19b7a20e423ab23ebf0c6de84c60e78ec71929327a16920450295099316f42db88f708ae33917957e736f26010b973ec699ddc0115fe2bf472e005adf21c1e2c5425262c6f4f17e8d158}
\pessHexLine{07bf8c91e6b17e9a8270dd980d79b88abc07645587bc34a15a8023614923b54476abba4159bb1ac39662042b56222a4ca205367334d413ca260f7508ac3b68bd9067bb6b9ed2103021961268a7ec8847099423da7695a03a89440104dba6c6123e72508f76dd929100790211ecfa04fb1dc64b1b267b35c26ee58ff01c4bc5bbef062c063d9bad34aeb5b56daad414186a42d81748d71bf40a276d35fece84b8}
\pessHexLine{a39de122656b42bd61cf6b0ca4d875f67f87b269bc74ba4e53567475c818aded3a533bc65ebd1d7f6328da55699fafad96d7364f633e1564bfdd58a247fa88a519f5736a8f4b1fe855eb7bc7420c961849357f0f2aeb417d509fb752999df96e35366a85036c0d68acc3d2ad14463ab9a3be920a3533a6b54e53c9de97505388b93aa8a496b46b17d52511b68102db8ec6f8408d68ea407bb6aca253eeed5640}
\pessHexLine{06a74b5d77acb0032879ca20625562c4d17f462cf5bc5447632e4c4e6ed4e150d503517f769f5d7df7778cb1b3c19e3d8e315b159134afbefb23d3b099dd37a8e93c9839c9507288bd440a126bf8407efd7eede0ef7b03a14cf0f82e071cadabbdb1b26720fcd40eb887de9ec8f1ed1a43c8b50926cd0da99cc52b8bde3112bc60595dfdfe6f78673372aa6b8ab59bddb47f83350e9d07522a67cc16846e31a5}
\pessHexLine{8a22b6fcd9ab9ed196198102de5d8318373321d3bf534bc3ade435605bb46163d856ebb7401bd2b810729910a71db8d3547f1bc79ce949bbd8fac60b78dfbd89199369bf83632f6a66f5e657dffc15cae45666fd220c26d3635b1cbca0eac0b2faf1479f74de9cc01b983f234af86a208525ae02bb75c0039c1ac0ee41f222484e3aa5d875bdce7dd7e94c3091661f7ab7baab80b50e796f29303f0910ef28b9}
\pessHexLine{d0557fc94570db3b127f148ab2b91d478c19f554e6826bba509d66bc084bd75c2495e7b52130bf0507f0266cc9b60dbb89abe4485e334df26a558c47104167497b490bd3a13281ff03f837cd548c51cc962abe76dd8f295dc78729007135997bbde8386ab928b052986959654e32c7725a520b949ee823ec05bf028c5ed86d089c985e804dce7b85aa69b1b853a53a8cc14f13783b7b237df7883bc2900dc64d}
\pessHexLine{e5564f8c54bed478354daf656eb402bb0cb78c6244fe340bd8a28baa46751ae6cf9d8bb326c2b17190586be8369b6e8b2e3c422a1686fad4f37ad79676afa46c04d3492bbab562fdad0bbaf14ea8270a95ab6bdce65526b4c46f0f145aa9c54f4a2f5289d022376ca1c5aa127974d9b9ea565a2e213149f76cc6c26b4b2eb1978b690be53394570cd7411079010e6f19b57683b8b5eed126a2bda01b8a346d0b}
\pessHexLine{b1ca172a8d7769b7beebd621bea91f6d67f69d07d2aeaf1aebc65c972b209da4be001a3066d0ccbcfb758d97a089179785f8da7e77c57ec5e510202ae2273c5d8b72fb1ac021ce865c0bb81a4e3043e64c6033c26107e0d434e519775f026a73b567c4a5fbd6115e2c1743ad34e063013afdf17bf6b29bb2b5c3bea3701a415e0c9b239d7a36e625143ede60e0c5149fbe4ab29beef9f529d0653d429c039909}
\pessHexLine{e68048ca26b843f01c5b6777c5cc989a626f6c536c12bca18ed61b0a5390f9fea5b6dda7fc52010e60f1767fa12725b2acaea0b62c6b5c6e1dfefb72476a15c0ce31527f1fcb8d8fb6e10748055b24eae7e7f98975b2c1a0a708e16f82b014798cff86be1cf61f504b03041400000008000000210019acf39d0d0700002c1900002f000000416e616c797369732f515241434d50726570617265645061646465}
\pessHexLine{64466f7572696572556e69746172792e6c65616eb5194d6fe344f49e5ff138e168bd29adc4a5222b7597568bc442b65d1669ab624dec71325a7bec8cc769d255250408c10d0e88e34a9c40e2ce7df927fd25bc37633b7662a7dbdd50b58dfdfce67d7ff945c469a2341c49162d33910d9e9e1e3d7a32523c658a072316043c38497225b8eaf5f6ee7f00cfa61c520386020e97890a4064904ba1995a42224123}
\pessHexLine{16975a28449e225d9f4510b16592eb01dcdfeb4916f32c653e87d1f1d9599367af97a45cc2d39c499dc747711a8910cf6b9154408bda003d3d79565e3e66018b990a1a74ac26c70beee774cc3ecb7cfc08e0a1987c9972a497a8acd79389f49338cd351b471c32ee1bfc5ec6b597a48665cc168f39537acc99ce60ffe38fe8a7d74b959833cd214a485b2133cda45f1aabb0d557d6440f857ece7d70241cc2cd}
\pessHexLine{0fbff5f1e34448bd4c3938c53389c0610f4af820098f67b998838300700ebe91fd3edcbcfed362e35304bbc58d4ee826cc2578307c002a8c1a3737afffeaf5e64c09a3e0ab9995e11acebfe02fb84a6076b1d225e02184791415e23f679108c0896125388a0865247c9da897d6ad33209c7f7f87874912c1cdcfdfc3ab0529b92275a230060abcbd3d580c0e06fb83398b3e995dc3e5942b8e845111941b0f0e}
\pessHexLine{4955c75920ca814bfff1b3ef3aa9e2a1587c2603be002743ba3eff54c45c66e8256f9ce432c860d61fec833db28f470ffafd8280e1e6459acc01e8ae79c5cb7188153e2d653a7cf1240990926ba1867979b95f5e1e201409453cd41e522342e3a5b18e4217a25d5105fbab5c8d52225f97f2803ec3884dac1c0099885338afa976d1231293e96d6489584559d0c992ae3b2d89b3348d9670968f4d4cf18536d0}
\pessHexLine{299b73980a74d05b5bd4310ceac6812118584dc2921f8663c50b802f98af814e190f48a61fb10c932b4467c0d420f9532627980b4ea5d35dbcbd299b31449f44f4ace92ee17c2a6a718ef52a513c2e92f558b18c7b31cbb246ac3b687d38d384efb44772bf4c087bb691fa86a809f7797f689eaf9c19710d73935b08d9ccb7d9e110ed8b470b54b4444025915b7413b65db985395fcbad828039e8988232c8f2}
\pessHexLine{f8512227aa10a080a2ada3db72f6cddf2b4116d7fdfe402b2633a37f9d3656f095c49422b90c93283036ea595fdcfcf80b27648f2a2f38562594dc1c4657ca44c567b36e83c202d3da307e5b4ae608659649b74462949e97a5968ed31fdd108a6fccb38f576ffea942f3e6a75fadd9b7963e778371cdbb2313d0061d5d54644777d05015a3182e10772e009911395445c823cf6c607b9c44baa8d2a86eb45425}
\pessHexLine{8167bb587838ac02737b73183e28145a17d4302a0e7fcec63c32c7b6c95f98c82d08ee40b43b5bafce1c47863214e31adb979ca76da4efa4af21420abf0fc76da4cbfc28eb75833ae5034e12a6f61874335bb46bd01f50a2a30378c6d51cc7aded1ad92cabfac6064f2392ed7c8ba29a1729f9f6c5826a21358396a2601ed5fbf00611b7aa652ea2635ce1e8a8979dbd0427be10c97b7cf6aebda441c7a810b2}
\pessHexLine{089599a306381beb539a0dcc5c28343f42ab0b260bec01c104d6f52b3b2c631759351d741e3665581435b8c1c66da3564dcf03954bcfb8c8ad04b0f79d66184d77d95247f93812bea15937c8465f6d769aad41550fa9baeb6bacdc66bca04b3dbaf2b2190e725accb9c535af2c3a0fb879da699142d55334e58e270d24b9d52a2d918d47dcf5d9c75df79cbb1ed16ef13ab396e1b7cc5578d9543687bb26c346}
\pessHexLine{523bf93dd4b3e3617eafb314b4e4c278e9f98890c1943a447376c2ca549b175a6ac374e162da785ae5dc1d8901229479511f6b3beaa44e3e17125f2ccdec548e039d0d075b4e0ef760db73ec0f5e63e68d594ae6df10add4ab5da55bfc99c579d474a86faebe33ae7d5fc7fa70f3ed1f90f787f6a2cbc5ffb72749c9777565a9c45657b6b98a986e32bfd559492c74ed6d1e4bdbd6a2bc837c6cafc7f5a46cc7}
\pessHexLine{2833b3a39eb739b5ab361b1305c1ddd5df65f876d8a135863b2c72579dcdbe81e6bd0bdacfdd37fb392ccf974c05c064408b0daeb26a6747bbba0c98e2c0d6f775149e10926e664747ab9fb6dd5573fd0315b4c340768b95844fb0458c6c87107262f3e295319dddf2a0dadd4dac18fae6db1029530d5e7d03b3d16a4b73344937d62b5bcf545c8a52fa6163dd618708cc9fe2beabc450bba5378c8111810609}
\pessHexLine{5367a8e018c846a7bd2808526570ee3cf4add5a341d9060aa2b05e0edcb5767d51694cc9d2a6b20ff9ae55764f314e1e27a84ea387eed206a6beb61ac13c596f7224c0f5e6ac65c7378af5550616d926685e8cb9d4568a09ce8899dd8d9b772a5ab2d8fd32b071926b103aa35589dd8367a6f0a03698c74b18b34c60e24a7f6a0098dc6a2cb4a2d42bf7f01304b189cdded659d3ab316c54bcabce3dcfbbf7f0}
\pessHexLine{e614ea5c6135b6c5eeaa635ca578c022b9da70d81ddfa99579eb8cebbce41aaef0686ecbcd4a4f2f5409bdfdafbe30705a8b9a51f50aa3b8c765407f6ddf4cfc07504b03041400000008000000210010c0700ca6060000ad14000025000000416e616c797369732f515241434d50726570617265645061646465644c6f61642e6c65616eb558cd6edb4610bef329a6371290e5da680f35ea028e1023059cd491}
\pessHexLine{d3c64890082b72686d42eed2cba52cb9e8a945815c0b143d15b9f4d03e41efed9bf8493ab34bea9752a2b6316cc99cdd9d9df9f69b9fa5cc0b6d2c9c28914d4b59761ff74f7a0fcf0d16c260722e920493535d1989e66b25ad30d3406e5bd1d75658a95510ecef7d044f4608f56ab8d12601a112b024b4238308a9249548c2ab0cc1d42b4bd08a7e110ab779901abcae50c5d30e589963073231c4cc69f20b33}
\pessHexLine{31d595edc2de7ea0448e65216284f3fb1717cb9605812e50c1e34a285be5277991c954c66ecb46e8a72e891e8844e4822caf9f1f9f3e59d6c326f4a4892b699764f755ac13a9ae96844fb5795ddb270a344fa54af44d1f633d4602d6e9edbbed45d6d364214ec0cfe989a2c0e481c8c6580681d2a43c2f2a2b86e47f89b147bc443bd085b33e179307288c1da2b0251c7cfa31ff044161e45810e2998e450652}
\pessHexLine{9556a8b841fa4c8be49eb4df600ca18223b8fbe1e788be4ea5b2d30221acc714098f0368e45d9ddebfaee41842124078f8524511dcbdfdddcfa6511277ea07abf921ad140ce0f80b3069b6f470f7f68f20180b239d5bdf5ed2e64f6887efe07963c3e58bb90f09a69e00046a72e63800a199db1d8697f0f72fc0a310dec8c48ec0906924baa7754636bef91edc8c7079ca7cc6cd080d92a76436593921b7219c}
\pessHexLine{740fba071dfe3ca4cfc38886a51acfc779020f740f22f7e5666498da014de3198b0ed3909157a3f6b165478b229b36144a16fc0cc54496f4e02d3e823a4821dcea5a7d8406895cc4b1701547c356038435771f55391a193341d0749b406db6721684a987005a40278f9c3a70f01c76c7c43d36ffd7684fa729b196e6ec8787472c79496734779d52853698afb83fc0eb8d088404245c585efc0e08080367d50a}
\pessHexLine{b4c6fb338663c009c695c5a7d28ebe5cc0a9a713aca745e0ce6d38254d04004e2c4c18d71b78beacb653433d70e2ceaae6ce4cf1a01e2a5fb01ea6c1fede9ecba314177694a395315c7ed577f94f526c1ba4dc51f2303a5724525e34baaa136d4609d6882c184ae5ce6a29d572a6e54925a5cd6608af64494b5c3a9d85d8b9d15746e433726d02dfe578e6c0dd8f3fad459e877b278266c48d1e234cc932af6a}
\pessHexLine{a3439ffbd0a71dde92d91af6ba2c278bdace338afc682f08669c5a776c2bb1b6f9e6a36517eab5e25a73cfedc40434953af1a7b234d0302e1e9112841a0ebfb39bd28ec10cb8859963b2e5d859dfa2e57df8dfaeb3350608dd95f49d5659e686db8835c39ab2cf10cdcec98db9533156ed48a722a3a8a9d316a55c91152351a3459b4fa2a8d631deacc39a6a51c510ed9a86b0f2c41bd704acd693db2a0aab2c}
\pessHexLine{5c0362f71cb706341d5fc3309fd56bc90ab5fe03742e22fe356c5bd7bf7b7fcf6b18343c6c0df5ce4ee2593e9e3728d7fe8ca83f7984cfd068607e8be1905232f8cef9a2a0de8cd26fd39e5c430e0ae64d0af334e4a3e2233ba543aa9be553c319d9cd8eb61df0bc3af8160e728e4daa1e166c65a895ae54557241481283658925352b56c32d1b1b6b4ca90196a86cd9251db20c5e2316a5ab0852515003156a}
\pessHexLine{9940aacdbc4af8967dcf178bc283c46584abd094746655ae66b5a35802a137df1042c6a18012eecd78ce4d926f8748744645c8c97d669dd469781b4c47757c7854650aaefda2468dbcf8fc9a3d20e4ebe6da75ffb622acbc0d0b7bbb062e5c587bf4eca14ee09a08854cbb95febccb58ce8bca468f074357923f94dfdc9ef532591474e3e82a6df28beb8a3b8270f311cc2d59b06012ddbdf9ed93fdcf6689a0}
\pessHexLine{52a9ce92cd7ed19492b1a4efbffea48e49c4761d65ef3cf1706dbf815fc7160f549553246df4a5d386fc0b1f01fdca3732be19921c9d754034b74fbae9b87c967822acde413da183d91db403e588e29cae6f33e6bb6b27694c84154e91a1bc458b698ec8322863723b1e6de03e27d9c5c337ef38fec562d79a4aea4cd2e410bacbda33d6e4feeb7b26172db777c799ba1bf21c6ba90d3bb2863bf6f60060b77d}
\pessHexLine{cbbb8bf36bddd456049a1ad702f8e2960b5bad16be5ddd6daa1b17a05b2e404b40331779d96a95a21b7278eb6f8f51e7962e8611f0e361b43dd6d8ca7941fe1f0ecba3bb2361a8a02ed4d3968e85cb63acd59581031f923dad5e5557759fe32b0e556942643875124a1415dd035f69aa489442bcf13eae9a5748dc4d76b8b8083394344cc624d2d8e92ca8e7ef809a6b4be9e26f0b190da6997f5fb23b236f49}
\pessHexLine{b43d183f1c691bce3190e70ec75be2d37b2f8fba52f97be2bce3a7cc4d38c6d8f790c0fb6b83f03535c6b791bffeba17090daa83d4e87c502cbc48dbc148f2691c04a812fe6b7b85f70f504b030414000000080000002100ec7c95a608050000bd0f000028000000416e616c797369732f515241434d507265706172656450616464656453616d706c65722e6c65616ebd574b6fdb4610bef3574c4fa5225b7e}
\pessHexLine{24055aa32e20bb7613e4e5471c03311261458ec46dc95d6a7729592872eba53fa0c722971edabfe55fd2d9076549a694d6706bc010b99ce737df0c87bc28a532d0152c9f6aae3ba767ddc397270a4ba6303d61698ae9b1ac14477521b8616a1af1751a87324385c274c530471d455b9b5fc08546301982c2312acdfb3942e90c43b00c13a952e0c24915c8744596209db294279bcc5a8a9831589466838c18c6}
\pessHexLine{051743278cd72c31a05951e66426671360822c190de48a0f389949a4d08609d381cdad48b00275c9128493a3f3f3c5d0a3489628e0b422e1aae89249329030c3a580ef51683ce0e1a29b0fa5e2262b5eb08957bae4229593435696041a1f4bb370f28651ce7ae1e829cbc74b478792626643f4165fcab4ca993a504c2499f513092912599495b1d6406362238b228da6274b1765c1ae9f2253a68f8c10d8f96a}
\pessHexLine{dbfe4551a9f89819845c262c27982d1c495d83738fdd01376f318158c01edcfcf25b8b7e8eb930d312210ecf041dee47509f77e4e06854f131c47400f1ee07d16ac1cda73fbd343da5e38d7063a4bd1954027ab0ff1da841be7073f3e9af281a33c55d663f8f7c0c1fe1ea15be432561f4fef6699ce3c080e2c3cc90d80bae8d8f374e73485588def26e13de10414a25fbaccf736ea6f65a0ebed4813444960d}
\pessHexLine{10720295aed9443c5aa666e4a839c92471980bcb5ffad590e2800b92929eb34478ae66aa0345761cdd482c1cba7e3841758e24106736c511dcfcfa07ecc2079f532747313419b47d72e1b6d522c401629bec99ac84ad1899d0300783cb9c1038b8ad1d1106e2d79e15f13be2128c5aa17c391ac03ca71b58ed36c88dad94c2c43213d36782c877c731503226c86b028d98454a3eeb57d43d633c966ac20845eb}
\pessHexLine{357efc28a6dff62e853326ad8c8d1132cbba82695d1bd8871d6ba43f75c9a79a460e419d4fe1ca0bbc77e76a02570d7e7a3872ae7a14d9c6c09fd53dde735eeaa7de8ca7c362965e6e55aa4a1aeaa7e0d5423d277850e74049c575ab2436fdf8d252c949515523e28d545834f0c326f09f53c4e9347173b4b73f6a35a74ec9edd33c9d9bf0b5d62af1ba889518c83c6df2d7648e14e64abea2c4bd50c2e5260b}
\pessHexLine{038d10248edb682c8473e8110a999d1314a47db280a407f2df40ff4fbbae4f83de3d76af1c9f8c7b2dd87c3b86d19cbd8b610e14e9bcfbf6bcf3f64e5d793b4b8d9da50df8aea84c330103769e80ff377ccb8c9c157215231d3ce4ed0e2b6bcd752aab99596b37996c62e652ebde6564d7ef2ef78294de6b354071662f531299d77d48ca5e722390e69e536fb7c3a80a0cf64b567ae6e7e4b4a92c4011c60d48}
\pessHexLine{aea943330f0362f7e5e12d68019d26e01e8ea8b3faae25aa43c7b3d519804582d546ee68a7355ae9e7885b9b68b21bcdbf2e977a9d183bdb9766db7799d1724ffbe2e66c4757764b556101d76eef992dd9784ddb72c24da4ab24b114aab76e60c64986972b09bac79a2cfb15694df56b5bf71f459fe91d88b9b57c5c09b74b779e891fed564d1b49fc134e7d29ec048fb95a23e68b35aa8771e6962b78b21ced}
\pessHexLine{32a548f2e22d09ce8bac9aa8a7f7226a9cd9cb6df8d6b69937744c0747ae04274a0e38d5201424f6a7a1d89da2ca0df725a54e2ffcb7c8736ce87abbf4535c330f3f54d6dc1e11d587fbe8c1fdd51d18ef7ef364fbb14bf6f7166cc1ceeed7ee83c7399e71e79e7d7a4a19cd5a6da9736ea7935d20fdfad8d4733302afeb696220b1cb91c6f2c13a06aa1b55ca4319452852fbdff4c5fa37504b030414000000}
\pessHexLine{080000002100af5e42f1160800004d19000027000000416e616c797369732f515241434d507265706172656450686173654465636f6465722e6c65616eb558dd6edcc615bee7539ca22840ae29da96dd3456a306b66227066c59b68bba88216d66c9d9e528e4cceecc50ca06b928d0a2706f0b14bdcc4d81b64fd0fbf64df4243d6786e47277b99494a6177156c3397fdff91f51ce95b6f058b2626984495ebf}
\pessHexLine{797cf4f244f339d33c3b5239d75cda67aad282eb40f8cb274fdfbe4dde299d3dd6c2e625b7223d66565cf020b8bbf793e0a7f0865f706dc4a4e020a4e533ae619e33c321e3a9ca849c05c1af730e859a899415f537ae99a93487ca70034aae48b5aa2411c5305545a12e79069325a07a556a859241a9b2aa50f0d5e22b603283dfbe7a43a40a2c8960135e2440d2a6420acbf72e516f986b35d3ac8454957351}
\pessHexLine{a03c9b0b13a839ea402c01a9f5ca06e98c8319b3789344686eacd2f4475180b0a8eea50464fc355c0a3c4e82bdbb412059c9cd9ca5dce3b5066c40b224bcae98b4557942f63f212b0dacc37a52eb595f7c5ccce0f1f3cf1bb0a592644065196969b88723b8605ab893700125483880ab3ffc2582f7c7fc4bae152c4e83804d26689f07fe33f209d7ef446673083b040787487e07ffbe03fbe4d93d07236b9503}
\pessHexLine{0765ae8acc38ac6555127e4a839a82e48c50dadb726240571795b202032b7670128278596415879533134014333e5dd3b201e4009a5fe1b611684304f7e1115a100024c6f2398449aaa4b1103e11f6373c4dd41451843184fba3451445f0c9779dab655558312f96c8e4dec6a75d5cceca2d2e2ccb601f1edc90c1a88f45262e44c6e121fcfc465c169bf49a974c4804063e825f44c49012eb51146c01fb5c62}
\pessHexLine{1c41b84464bf7ca9325408ce0015c2bf9f0989405cfdf1cfe0c5ed84dcc13dad246a72f82bd8d06d995cb002e3be14b6138a98a9c15c8b0b4c2d8a214caab2cfdf638ec4bddaa1445857a8090c17fc51e229b74da5405f46f0311c3a16c824ec8d0d18f55a8249d11b0370b76607b0c3c5f033d8721be59a9e166d9661191406a4824bcdb06050ee20522ecb9a44eaa69b765fe6d5a4c0ac74a181e5c2b8041a}
\pessHexLine{0235555a63d180305f20b00bb8fad3df80804557fe7fa1de4426747d810ad6c12182b18c086107ca64892439c3ea9b5fa246a44b6ff0c12126c9887c20f17f84734b0d60b06f6147c17c7ebf451cc35c5d8e31554fdd554dcda991f81225de834f9cd4d2f3c3db4660f51576a5d871e79adc7d0d7b4eb67673b4628c3850d1192319f1cb5fae74a8c9fcd5d6439bc4051f13bd9a128b71c1a7846b7ebcd2b1c3}
\pessHexLine{46de948d16b3dcf159a94361e1e3bf038b3b1817b6bd853c48d66831f2779dbc113967b4e11a7d89c5a0369e19a352ef06fe0dc3b86c3ed45a39abf6215c3f060cde7c899a47ad7853956be2ef5040d40af7478f779a2af98cb55cf6179ec9ad0917cb35e9b725ff962ae301f4e6c4f5cc1c7c8ed11774d0cbc5bb0a5ab9e4845d4597fcc1e6d40beba4e50b0a0fabd00b63be08d6b2abbee23f56d8ca63583f}
\pessHexLine{c27eb6718499b771823e8d834e95f0a7ae56c43e245436f65a1496dcd477ba58f69d626078d6db9f08f51e92b071cf46dcf777c01dccbb4cae89c41bb118fd084c06c33a3a6dfcfadec74fecdb0ecf9ee33fdfc4ae33b848c2d1f888197bba3d50bcaa2cd67e53cf0fd2cd0ff4eb11fce7afeec7b55384a02922fc38a6db498a525e3c75265412f7806c5bf35f7ae3221051ef84fb39f6d29c92a29efab3a166}
\pessHexLine{d6cbe124c71d0937962734b13a3def6305edcfc63bf0801ad2b60275b364629620b885498cf896d39cbd39d06f227a24745ae1f4e404f7ad5f49bda80c98b5feadf19137b899f00b5c933446fadada435b150d193e1eb2765e779b1693b8164c84d54c2f03b772615bc51b5c5fd0a442740a9b89c02513ac28b9df1c569b145da255aab342ed9a5d6a10c69ae33e877add6876f1930bc5e213a50acee4918f00}
\pessHexLine{9dbcb53479863b9dec51ab19e4c2ed461f7e87a1e9c33adce9ff3a07614ba2e60c15133418bd434b774574578b4e6083698728accbc688992c718f1a98ba44a37c4a6af44070447f3dd3aa1cb2a699916f13d3a86cefd4d8c4713b35a20147ca58cc718c0a74642decfefea6b06e76dda70c7bf870f04a74b61f51f71f61f9f9f077c7f6eac3efc1fee040689c3a648feb96c74a97ac40103278a519428fe1c8}
\pessHexLine{8b849773bb7c8e2bb1c6f4b0eeada1f566b8a2c1b68759917ccdd1b1e1eb0a33eb055baa8a10c212e1de4cc65132614698a78b4a5c246659968876d4098eff959b8d5acc503717f43188ba05fe68650fbbc26a5feacb1481de3adcf5c96ce978def49bb8655ba0dd96e919b76e20c2c2e1cbdeb0922d3932eeadb5c8c7fcb04a1bc17994788d866dafb52600c2a10b06cecebafad6b5f99861a595db23609420}
\pessHexLine{d10b33f90ccedd9eb59ac7d5c43204efeafb7fe493d8c6398b731de7eaeafb7fd2958196b32ac7031d752b71baa00c54305c8950295fbf685a75a248c94fc7ad929f8e5149fcf8ef7f353b008dd003bb2a3d90602dc5a5b45ebd9b6d2437a7805b693ee92c22f924c1de260d8e52ae5e53c38abc34ec7f38ae9fafc66e3761e4cdd18ed5b3b6dc8f363447f9f1261e5cd3fd6b1ef6bba5d7b02393c2febccecd}
\pessHexLine{eb96839a060fce13615e3431b86baaaa3f37bb42239113be6b7bfcae79ae7fb95f8fc14eddba65f4ae19d641bbc3a5dd2f6ac26697c8cfe31a8298c61a91f1b1d5155dc75c4be8e7184794d35564f00eee7560f43e68d120f5ba62193d26a734d8a8149b4b0626c5933487897bcf99d6cf36860c4d7d0fd9fd64d3e945634f7f00c3cdaaeda40f078b35b6c97b0ff6af6ba3ee1d78fd3da63b498f5d311f4e7e}
\pessHexLine{4f95ba223c9098294e02dec2d53e7ffb5cee66721ac07513d6f69e8034b2c08195ea5d1d52799ca7b8e870d40cffeb7bd5ff2f504b030414000000080000002100d992572372060000fc12000024000000416e616c797369732f515241434d50726570617265645069766f74426974732e6c65616ec558cb6edb4614ddeb2b6e76644333b6806edcb880f3e803751b3509da45e030236a64b2a66658ce509293}
\pessHexLine{7457e4035a749d6dfb5bfe929e3b43521225c74213a00e12939c99fb38f7dcc7249f95bab274aa4471657213fff8f4f4e1f70fb54a2b69e5289f6bfbb3ae2683c1bd833bf4548a09d94c5229d24b39a19297f17255682c0843b99ae4f37c528b828adcda421e487c118a167925692e8a5a9a980eee0d949849032992468f9f3df34a47952c4525a14b9752d173312e24eb1e55faa212337a965f283959fb3218}
\pessHexLine{28d8a967656d792f1999da5cabc1c0489be8929f692696df4851d9b114d6d0d1e787fc831db6aa535bc328e7e2831c8bc182141dd3f5ef7f85b4c864250744bab6fe139e533d917869cde1dd58c64225a7060b67b9b1147c95bbcfe1605056f95c584913392593e553dba1496f3a55bf412d7f39263ea8c29e8240dd1de2db09b4c4c6ca92825854b9cd66d2e6295e52ad5829ecff49a6b19efe202cce0dc330}
\pessHexLine{a4fb6f6f3ae4622429d0c5849cf2a3908269254d067dc7273022b83c3ec1c7430ac657b03fc5f6702573a295a4648783a0c49bce2fef51eb0079f947eb125712c0295dc9590fa624d55585987e08aec093aafd40d7effe208f062d42184bd8d10635c8f8714ef769f872c1af43bc0e57af392b69e4392d27d403760e57bcd05e40797b184b1c6e05b4806cc908e6f73c22e32b8832f9ac24ad8a2b7ab129326a}
\pessHexLine{04440d1d9cf0e849e97ff38ed32ea6ed9676d59968944e130ef15a4c0fc3c87dde0af68d0b47a1970641c96b59e9084ec448d23a9567cfa3eb777ffae747df5a1901c06895a4dee1046423e09e0dcfb9861cd07712849422cdc8d4692a8dc9e7920abda0716e010992c98a5ce5eac2151a4f5587efa503d9550f265cd9e6ed434ecb0f2614be3a5eac521dbbe1d55b10fce44bba7effb78a3ca955f4e2fcfafd}
\pessHexLine{3f6e2dbb7b8455e77c21ad8f2787ad17f960717c02f6b0ce6e2f3c2878eba68dcdcea065864739a4ac3be72b4ca3221625cae0c4098b79c56d83b1ee034a4cc41f237819a7c2d8b3c7ee788c3ae8fd3ff627b938b14b8336c7368cda2bc5525d2bdb25d1ff93700ccf681b5377cad9e7768d9cbbf14ca0e64d6b4539c7371839f836b2330fe30b69cfccf8111d86503b1213d0ec915446a23c5e3047bcd7f32e}
\pessHexLine{53d1db6ad75f9a950ba964258afc35735561e302e9e898c379c28aab69e1de99e894519eb57cca04389fed6053170ee757636b933f04b87c62af4ac6061891eb40ec7cc26d21dae1d4b913502de8c57a55494aa0962f23d610b51168e0495c2422e2b4b7d2b0325707ce578e2c4a44f110515d7458f1cff88acdb095b8d3301c4564ccb9cdb8e0c402b01ffa13a467f242349b9c7b087e36ec7bbb28a3a67524}
\pessHexLine{68dff0f781d645cc8f89509388367cf2d9d360c278c4b9fae5f1af11b5fbbd077229003742d365e5ada53df425bc313708181ad4a9a4908991c514f11a86b04a289314700314ceec4de9c7edd9ec9f7c4df3d9595756a9107abe3bd927c3cf1a09fbd1782f12fba0f4d9d7eb5f5d389c1d5d3c36be469077fe4513fe8d79a2563c633a699bf034a3e7279d978e3e3c2f997a8c7082266e626a0cf88f3313b7c0}
\pessHexLine{53c2dceaf0dd1ca0334cd0025c9707636164a76926cc654c5fd702f175a7c6720a2a0d6ad37649b974f661ef982b979e1246ee5a350d765a178da242ebcbba5cb550277fd5157b387ba36e62e26637f59073917613f3beadafaddce86a38e79a5ab01ef9c688b0ed85bcc9753d7ee83a1b63fa4401ba29c435b792c80153f0480e38305f1cf07c812398eb1550c123aa9e910af6b30fae0e0c748532899b5083}
\pessHexLine{f973beea541a026a83232cd1e0e2e28063ec11af57955eac37d2570edd2ed93711dedd6db791bebdc52edbfb0697406662ce9159a2fbab0b9b712deeb75b7f6ea3e5b68ab747d4dd97c0b821646090b0b46472f79b738f51ad86d6b08f6bd2cbae88f9068a7e830b8573afd747fc3a83b4de03dd78b5e403f4d237aba0bfcc157bd9556f3f72b9025fea051778fe058ea077af6539017d3818768a3974bb79bc}
\pessHexLine{df0d61dbe870adb5ae75c4351d1f7d5ff8d43786bdee0cab81c4cd1e26c345603ff2f586360f1346f669a567dcb45a23d6b14d50c9fd40837f114e4af007340a5aea84e71dc2cddd4cb493d626b36f1836b627ae840d3b2757ab9decdde377cb852e83835bf9d30d20bbd802eef3c468063796a21d93c76d25bf193e7a39ded4f6f6f08d13c8dde1e6a5771bd27536ef373dec18a6fca80a4880ed6c864b27ce}
\pessHexLine{f1df5dffd1f42f504b0304140000000800000021004f04db488c050000930e000026000000416e616c797369732f515241434d50726570617265645075626c696350686173652e6c65616ea557cd6edb4610bef329a6e8856a64ba31d04b5b1770540708901f257151208623acc815b90ab5a4964bfda0e8a5280af45aa0c7223db64fd07b1fc54fd26f762951a22537400c58227767e7e79b996f566a5616c6}
\pessHexLine{d28516f9ba5255f4f2d5c5e0d9d0c85218995caa54eaca0a2bab4079c197b5d0b69e5de46934346aa6ac5a489c7a7cd5be06c1e9c927c1a734cca031163995f53857318d95a53213159405970b69d66464a5925a9ee6622c212694a11adb64334972a52aab744a5ab0529ae0e324852b1417da9a22cf65123875115d41bedc9827786bbd0ebb2c48c4b6860f4b65f8646112a5391e123ac19922a963f8235710}
\pessHexLine{cbd7ee509c098337e97c494869b75a3690906c31898293d320d06226ab52c4928697af5fef0318044529f50e68102f745ccccada8a712ea992b155850e828530caad8473fa926e7ffebd47d7cfe51b690a9adf0401a25b70ec899c502e2776c8817fcf31fda0bdfc8f142a3c3d86bfbad73c84fa013f9fd3edfbbf54b410799fc66bca0440c2a28a54f5d47e45c54ca6e2f6fddffb568c4ab3c366a6f799d10f}
\pessHexLine{a6770c4d8f1a02b28591335f166c67a43b11ed19db8f5cd1edaf7f76fd9cb2c1f13a20240e5542199e9c1f59c63ba89dd45c989475b29f3bfbaac5046b15ea9d0a8d9ab8deb3daef18bc2161a11b275c7441c0d8b9708628e70b9d724a7d182ea9fcf5075b3aa3cfe8951479542a3c85e1d95bfe3e7bbb2fd9a3539a77943e126854804e8656ad709b88db5f7e736f673003bf26b5a67774fe0d3a485f2d8bcb}
\pessHexLine{79ad1651b59ecde0d784de3914be2657e5501971f73c42a7fa0d99579256dbc5d0ad9ee85eafe3d3b6f9efc91e48a215dbd40c1c8cda8676b052d8c9738fc26e96b1d401798e7ad82e6f4a89973a9e0e94896b8472d4cff31dd5adbf5e7d1437a723392bed9a99eec4b34f0e0248365cb504cda0aa2a2a0b54e152554c672dc3604dea04e289126901e68d824785cd68ec12ebb985401f3804daa99885960afb}
\pessHexLine{7cb6a1b372c3ad5d5e8b089cb4d7563b418f24805e1f0d3d6c0b0a69210a8bda1eae2cc0e425c23bb83640cd84356a452f40a5b97c562432f7903d41ec06512148f05e8fd844d8296d57d93d3a7726d0c81327754e87c47cd9ba9d6f55eaecf32ac7e56af7f32d1f98255d77bdedef15653447d96d5e464daa473e921b68c064d029caf33badac30eb17a534c216263252219d2b0a1b9e7fad52e4a236505863}
\pessHexLine{e8554f78d7f59dc7b1e7dacf03089383fdf2dfa8fd98368009f46983df7d10d3a841e6b81fa39deaead3338746b4a9dc9128cb7ccde08cd7a398673b65056ae678c220faef3f54d5e3cab294f3d113708e733b1c75d8e7bba870142d6db931b7cd39ff3926bfded7d5a70ea97bdebfd9f1c67c98377732c2eeb48439fd40773a4365c70f013f06b830e47215810f765b6e27e3ae6d7fea61826c649fb40d44f4}
\pessHexLine{061d185536b9489201ae377edc38d7dcc8f14e6e26090bd3bcb7e735974847894f7ddfebb60577540ed2157620aa0649a25a4f8a3ce90cc466afacab8c6bc636ef6e36d3c38d45dcfd8216b02cef67a69f897edbea374d29f9fde2a665e3862451b692af6ccdfdd39da40d83e78a0b5037848cfb98bb1126c20abea87a1ee5c1e1297de854f80431b9877a8b17cf8b7697834471300122573c7bd59487ef219e}
\pessHexLine{9c460ff9e30c23aa00e9ec5cf8e0910be652c4d9ce7db7094142982fb846e202a918d1134734cd76babddff2fd77f0fcc5d5ff4d8505e642757c227aa63ac6f4eef415785e46b9d429e6d4397df1d1aceb7de2149b497e141f4ef6322b728f89dd22d40e6023638c5f0c5efefdb099cf1e21f09bff4d02cff6003a98f20d4a3b996f46e0e10a99ef1541cc3510dfc58a67413d63c43ed36fcfb6a8356d735073}
\pessHexLine{03ea53d42febc77c2a7787d3871463786f35dee3e528b84360fb45d4a7ae798c8f5a23e5cf05dcad73bcce6668555c80f8ffd06fa6ff00504b030414000000080000002100aa8debb9e3070000cc19000023000000416e616c797369732f515241434d50726570617265645265636f766572792e6c65616eed59cd8fdcb615bfebaf78455040b267c7633b48e045b7c0eec66e8326f5da6e1d208ba9c0913823}
\pessHexLine{3612a925a9d999a4bd1545724c801e8b5c7a6881de7bcf9fb27f49df23458d341ff6da717bca61674622f93e7fef8b2baa5a690ba792956b23ccf8d9f3d3f34f2f34af99e6f9efd8ace42612fbf63ce7995a72bd8e22c36daa6a2b94848aadf0fd47bcb6053c9c4c265174efe867d17b10081ecd59669506c3aaba147201735596ea9ae7305bc3bc29cba352180bbaa3fd98bec03459c68dc10d5071661aa484}
\pessHexLine{7b8cc81b0ec2c01c1f85b40a6cc1c15eab23c399ce8a0d19ad1a2b24079490b620770e35131ad41c0a56cee15ae9dc8ce1252b45ce9c261af9185e91fe816ca4b96db4446615335f1864e956f0287794fc835808b413644a66cc72897f399052e3e8e85e1449646d6a9671b878fce2c5d0da51a46a2ec164f895c399583cadb966682ee3173ee2d2f033d1fe382d17c8cc16d527ec1aedab666c26888fc8ce95}
\pessHexLine{b45a95fed00543229f0999abeb5fb37289da7caaf2a664fa4c339915eeb0582a7bea2c0c5bae95a885aaeac61210c0f08c6c13454ba6857bf3d50caee0186efef2b73fc3e56ff9e75c2bb89a6ed6e392cfd19d625158dcf609f916f72610e725e41a727f3689a29ccfa1f282fd86af21ae71e563898c614321c1779fa3f4c4f2240234713513e48ed8eb77ce6a349cd366fc05127127af9243cb5e2a5cafd1f0}
\pessHexLine{95b03d05d0b551adc5129d475e559a57016f29bf3a245dac3b01f1a1a04d3d957a96a8e104346a833a002042b696630faffe81047e8e5ae3a9f112b1757c82e182870bb6e45070f2401cdf928e37784f5024da11043018eb0c2e37728f3a338f60af1d47ad06231f1553680c05765147819a92e51a2e891f499fe2f673666cd88881b2d0a77a01610369744b8f3898a6e4ccb8202ce570f3cd3f9cc2e392cb85}
\pessHexLine{2d864e711aa255e41adf3d707b1faf08f64f54a305d7e3aa29adc0c494098b24f73a2fd9782e7ee8acf9f704eec107ef3b726da242ae5eb6a7211df49c40f845699d2b93cef46a661986f6cdf7ff5c8d008d59488e1f2b8d1f6b7df3fdbf3ce4019e354cdaa63ac7bc290c06e3b9d2c8cb4ae43ac61c955e0bf79b9b54cdd3dbe90364910e4e2451b06c50e780f4b0823509eaadd10b90defe15d247359243eb}
\pessHexLine{6b5a5feb24f0af711bd794a78edfc29ade46b073f2f5f6074058234eb7b3e3b86e4cd19637130ce2f6fff01fd0f332fc14947361b506f9652b035f61ad2387a623da38da255d71bde0175887d225159e4edad4a846e687ad4e4c12c40432d2d770d9996c1a05ae319653a97495caa6a2ecb08bd4478f3ec487f8fe077007ee4f26f793646c51300345d4051a256536b75c3f6f6bedc1283b86a7be0188435ab9}
\pessHexLine{f9eb7740c5250e0b9f7960fa9270f7ae075f427eff138a8ac5f9e497506365a743f4ec168cc24aad69e99610f095c4b5173c0f75ec15d9c1efa41c3110b6d52209a17e1b4d7c8462aacc6977201c0f0c3890bac8b1f08564b625720b81b717dcc7e48a32dd7e7911238c88fff0ef0b96e73c774dc538f42f2f54d9788afd4368e85823bbd5bab34cbc6deb2d15832192f135f755c9f9142960e59974e1d748ec}
\pessHexLine{04f31dc7b5d68c42743e1128a41d9ba6c234927e89b501977ce82948a9276098faf037a6c162002d2a4570d977c628c06d3a849a532b2b985c7048313a6e9d7df66ae8a851946e51797d8ca37bb0a636a553737a1829b31f8994fdd5ec4e9bc5e29bafbf05ac42628e95baad393fb6e1d254c265cb00024286e6c38ac14bc361920c0beb6de1d6218b6cbf7568e4701592f988ec32e6ab1acbe8881066d73577}
\pessHexLine{10f3597f145047bec0d7d3ae54ca7e8d1a264a6a5149d56df1088e43e4c341680601a7ad1685dce06104f49962e44ef705474987ab2e36742f368a0ca57e87aeec226dcec85f6dfc389d7ce377a65439768b14b356937ac2f2d4bdea237c5334e91d5a4af24507df161de1754ac0f6e6d9bc726210833d521047cfbb6fe869179ec4123bdd0ae3e01ec2df87825ff6ceaedeb467dc838164d06b7759e67564bb}
\pessHexLine{4889dfd1c883728446c9f7fb1d1ebaf63ddb7207228abeb0a9f4e64e1dabb8df836f631d1bbb2a39ec40ba1b38825309cc5a5ed534f5d3786d68d486a59fc45153d3cc10d5edc8ade470ca768335e0604d55df0da9a72db1589654fa7038f772513f7226ec4b9ec10c85923aac7a8107cb3e1f164400e7d4dd8c5ad0611c5f69c51def2dedcfc29ea2208a4f1ae9a6e8f1c7f28f344f23b65eedcc7058bfd1e1}
\pessHexLine{8dabe3b390d8dfb497795dae8d9dc55fb4f5a5bfeaa67bf4009a19cd88f642d55181b3d6e98f1dac969bdb96028bbf01bee412e64a039398b8323fd92000745d3606160d098aabd4b738cec6b93ed4c5befb43fbf41308b641f07feb0b07d1b8838d7c800e345800c8a13671178efb3a282494b6bd539b5eac4b187edd64acc402402fba6bc4d01d319977f7853884621acf38b0685328a9ced16585b13880d3}
\pessHexLine{0e7fe186495f115aebc61abf47745e29dc85db2b401a7a879f605af44e17bc24e6ef6f4b76775bfedfbfc46dbd0dbb4ab6049fe1be2bb7fa00fee0a1bb97663f59c605fd9cc02f286b79324f6894f665fa42abb92839b68dde83b7ee098e4f861d4112f891741da75fb95c770c67add077fe677cbb787df0e8c3fe0030994c868df75bc6f3d665253df6abc6de2ba603d5c3e1829c8efe3c03740f3ac45baa23}
\pessHexLine{8ff16989c5fe19e95dd4afc0c9109bc38d51b1730533e93bfaa1b371b2197cfbd6c5b7b2c4644bb7fb6df75a9891d30dc7402e73fadbf7ff83ff02504b030414000000080000002100de634823f00c00002d2d000023000000416e616c797369732f515241434d5072657061726564526f746174696f6e2e6c65616edd5add6ee3c615bed7534cef482f2dafbd0eda3a7180d8bb86836653c74e1b2081971991}
\pessHexLine{2373608a430d49f9a729b05d0441d3abdcb405022c50147d85a2287a97def721fc243d67fe38a22859de6e7bd105124bc33367cefff9ce507c520a59930f0a9adf54bc1a7e72fac1e1f313c94a2a597ac67296d4420eb8a63a79767636fca4a145dd4c3e282e72f699909755491336186c6dfe889cd29a0be04412c1c6639e7056d484162919f382d76c3311452d450e4bb0975c09094f842475c648698e1c54}
\pessHexLine{7452e64c0ec9a7b8da8c729e105ecc98acd866356d8066530a51932aa1c0835770d6a46c6a9692d10d19f10a0406198664736b50d00953d219c17dd5060351b2825865e04c0e022bf9eda2269d5b3aab69cd9eb35a8250fd76505cad1d0e05ea724d3e6e260cb61ce6bc2c7971414e68c9e467bc48c5d531cd67ac22facb212d4b969ef099a8078342145a353a02458d5e8341c5ea58944aa809bd3e6654d623}
\pessHexLine{46eb8a6cbff318ff0d06332ab9daf3ab29d923775ffffed7e48b8fd9e74c0a323d1f0c4ac967a00549d9984823e8537ec1814530d21b42125cc3274f4cd404cc363ca15c86f008341a3149f6f6078404c1f5707befeeebefc3ad6047fd7d318a606da7b316b66783c7856493cef9f18ce60d5b5f0a389b10b3a7a3c9885c8764bf6faf6434e7b70c29407c081ae00266cf6f88f1d6905dd7e4bd77df57dc2b88}
\pessHexLine{7c220a78fa853a28b244344d63d97e9d34b9ff15a439a455ddb7c42791e24cdc791ffa641f220172bb057f455533d21ff038f5c13f1f28fdf3cd4651b0084963203947e5f23cbe1034afb4325fcc5b2a5a6ea2734cea4d9587108bc8924c440ac1da548cb06b9ad46016ccddfa4ab45938e6d72cdd2c0587d42fa5489ba4ae860364e238908c5684dae4963d4543a5af1fa04714eb10094a171a391bd744f28b}
\pessHexLine{ac86a58f78559bf54bf8faf973919269374ef9985c424c3c46990b885a1b98c86998b3e2a2ce36ec9a626c1637a76d10fbebd1e310b8b21cacd1cd23cfa85af26a38c20765a87c1f802895a9ad07bc26019642b3b7244ab3cbb0b3aa5585e5cb2144a2d6a1679b892d2555effec1a09b7c5a429b7c0fb4705f0e1a6719919ce0bde908a927c5f54782a6c098dde82dd3507fd15ba7a1516ad14cbd460a57d91f}
\pessHexLine{42c0667d92d3aa829a9fc3e7d14d9cd00a623b43ed5498c0ea0f7f2390819535abbc6ab347b38da0abc56c1a6b45c779b452c305ea1c169730322a9b0c8aa14d426ed3f3b628997a34d7393ec5b25f0d13d114758c86a9ceb516cb25d726ce2ed793dc5123f3b33682e199164d1bb1875792090121b9b60b2f5d0926bd754b872b9428552558c2415470e599420541450e6c18e39fefd1e7a6099f290c710a10}
\pessHexLine{62d880cd248174dd86fcde080e548a8721d922bb5e96ccf38e99945888bc13820c3f3e26ef91039b105f055d912cfdeb906c926077e3146aecb09a02a882a30fc2f0ee37fff8e1ef5f91bb6fff82e2ec18da17150ae32236a333c044f02cd0fd56913bc93599aecc31d4598c68605f65e28a6c1bd203a41013764143cb0f2af372eb1875176d14009f5254bce6335edf98b296f219443076a0588ce1d3ddab97}
\pessHexLine{206e87d43b18f1896788f933b4e7426bb57d12f4dacc190792a5a932a5b4cb56b72306d1ba8244edd9aa6912941be830927133c8774e28843b8385a6188b3ced46c360fe50dca5ccdd75b0d2e97568455ea6cbd62eba470244d4f97ff7cd77588050a888d051d57e00f3424f2ed88552aa80ea1017cd0423e3b13a09bcbd1bf691e6bc00785867a8de70fb3c446555c410e33cfce3b6d88467c39db983420d0d}
\pessHexLine{1cde572c27ac86766e013d922a18919a56071fe63afc97e59700df0763d32cd0b215a25a9c17beacf099b728c67a4ad09001b13fe268bd77012c28345f37a9ea667ea22eeb68b7f01580f8b81733dc0eb7fb5bd7434bda2d1811dbb6726d67241826f001a2627e7018ea21a7af9884abdb2d9c153a74d2e58a406c110638abc523e81f29b8eb4dacd7ab1cc682ae2cadd4ad93f429bef0bab0ed6efdd425b74d}
\pessHexLine{bf85cd7d7604fa0a9fc77c5c611b510d24061c0c73d052c9a23e2b9dabed36ea5b3c5c6792312c06e066309414b5dabcd90eb60070a59a730878a781143123f0058c3f0300d8a9686a1dd510e77d1038225798a649ce686106e62a01c22473f16e676635823ebb6649a3c642e3b6fa1ec7e9923d832535d59240fb90fcf38f24f067db432e9386d7c3cf705c9f7bf20c06d414ad78c5531015421cf61e089163}
\pessHexLine{8350e993b39a1ca2137b5273bab70f01d3753e56d1a650ec418331c5f80dc64d416ec9fefba4f7749a971955d241313d84e831aa797c6ad9dccb66c4ea1e2ef37cde501e320b3ddcddef3635debd05df69fb9b445c1221f6108f7980c76b3567d06c8deeeda275bc492004854c0e1b88692a6f50d1fbf31acda0c3022caa1968a5d7dc1d2caf543d47b5c95a8afca610130ef905c68060c8a0a9e3c8cf01aad6}
\pessHexLine{2e9bbddc8d8882d0c0b8a9c0a303388d49959eeafe2af7521e68d9759237e8793304eb1b23d3b13cae2a6f7b83e01086e2182b03e02ce77aedc1fe84a376978dc9d0cca4e4d11a3b301bda0d36cc1f78d03ed9d9dd08ea47ef848f9eb832ad91fa6a4eb16680c04301d1c1808e4692cd9c494ed9984956240f1f4661ed958eb0379d34d7eee6da39abe6cc551d36c9157228c1aa93258344a0347d028dd01eb6}
\pessHexLine{46ffd5841902c1bb977f583468172300911e3976146a7c31b11c927539c07c122c8e338a1bfcef55684f8099c686342c752e0cfcac87909a840b7860d34469af672dbef49acbba98ecc0f105ad576b0b00ce99cb9bd06a17fcd8ec8ef0dbfd5633d44f3513dcb360424372aaba6777bed536728394ec21b283aa316776e0cf7b9e0ffa21e7e91af01206d92374ff53dfd1b69af45ac80c659d139520b13a37ea}
\pessHexLine{bd9432570b199410869207c1a91a11d5b91b47bd7290586dd21a271fa680a860e6c30169d5669ccc34c1eb70f3a99ac9da50de38f214e94e9b448d6d4ec7f6c848c3c7499347eec657ade02dab1941d577368d615cb3d7287962d8c63ae27c832a9f6eed8664a34d5c5df6f43fbc058600803f181a500d028d60f51418f70fef78d27ec76ffedd835112742bc515de2d47448fbade8e89b29fab257ad8c58916}
\pessHexLine{7699e13ac2973931b0383f774cb593d0371ea7bb6fff04a5505f69b4b2ba3d63cef234c67e3367a71877984916cac2b8ab6a678ab5679f61bdf3bd733625811717a1a961bb9d509edf822e54bc2b731b56b8695bbf42c892c8f74470b465f99fcfdd4182306f73ea5cbc03749512dce15d3c66d15ae5b5bbc978c0b4fd67d709ab2a0736d54406c4e01a3073d43bb0c560a6043c049e007e0994286d3f7d31a1}
\pessHexLine{ee5ff02a76ee1ab095662d91b3def92eb2b7885d58766ae05ddc5e412ce9d6ef757af56ac8ae5bf36f5f9216b7446b34dacbd58dfae1fc1ed2b6d71d36b05d49184bf7f6ff4b4dfabe06edd005d32f8bde646459841f304b78f0a31d011492447d67ce5a4f7ebc81e550bba8de68459921852d1d1c39e04e577e4ebb5750408e9c1de0783257796cbddc77376bb1be3e5adba06b601dbfe7762ba392adad8978}
\pessHexLine{47ba46496ce916eaa26992b62e6afeedd5e42a47c6de9d89c13c3a0cd775af36e9e9eaf172d9bef62a6019c8b75503aa45363771dfaa6a80484aa5b18654b315a52811128a511d9b4bc165e340ed9728bf2eb97a654a07debe4ff57b811781f712f491ff9213affab311ccbe7bc423814d734466401140a5cbff8914639eb32153df48a0578f442339b80e9049cdc14c0942b26022d226a7f2673086994b21cf}
\pessHexLine{ca3aca9ccc1c4e38b84fe647dbe1838a16cb734ca665ec1c5d8954facef9c4b505d8fc7f55fd0250e8d193f07f5203d1f0a5a984683f8acfdbd9dcac8eecaa19d2cdf2bffe8aebed59a52ba79fb8c03e82736e4a004d14ef2e9feb403b90b448b28fe895bed2d4a6df588bd618631e04ae7e031bddf3f8ee9bef0ca09ec33c53a7cd2f7e09eaacafc8ba6abf7d557cf93fa6f510d502188e7fcc1d2360ef14f2}
\pessHexLine{266521c19ae2543c38b5ef345f9b7cef7f97e90db1e87d0c01dd837ed2ed8ec76a0e6f0550af23f12ddff2f7650eea90051a1b6348159a37aa58554b94d1bc9a28bb95e1ddf63d2b69b9410f3cf6ec746c15aa729a20867bb26194ea40b35e05150d4e3aea15e618fec6399b7fcde7ecfa62c7be02d612590a67d123a47d78f54ec464c40b6892948cc2f05e17e6c21d982cdcdebd55dcda6bb1a0a7361742c1}
\pessHexLine{27f5cb3c50e261578004cb0de6e8aabbc0fe79dbe319d3246924f6294fd9a9dd6a5d15a29374a05c866aac5b07721d7b985181c639a8f59f1a3cecdccdbc05079a4835c8f2b817311e4799ba41d66a4dde2092ba1395e97bbd301b42b5fd0590329fbac958bccee9dee6448b2fe0bd38f010b13a4bc14d15a5e606838fc7f8138af96d0ac42dfb7d41388419d96399298a3dd24bed7e13624b89aa23e6e6040f}
\pessHexLine{076600247e2e87bc90f391187a474c28fe4cd3305db4e9f6921fa664bcfb0b4bdb07955990ebddeffebc503de71e78454cd7d315f33b0271ebe41e380e41046e06fccd8a14ffebfbcdf0bf01504b030414000000080000002100328f64c953080000671e000028000000416e616c797369732f515241434d5072657061726564526f756e6465645461626c65732e6c65616eed194d6f2439f55ebfe2212ed593}
\pessHexLine{4ce7836897c99295929d0d83989d49260323ed2829b9abdc5d66abed8aedea4e2f42420821b8c10171e2c6913bf7e59fe497f09eedfaeaee74320323961591a2aeb29fdff7a74b4c4ba52d1c4b562c8c30c3f357c79f7d71a679c934cfde289d992832dc26aab4424998b29b573c7dca4b9bc30f777777a368e7f1f7a2efc36b362af863c379c63328c371306c5a16424e602e105eab4ad2f698a55669c4fb3a}
\pessHexLine{e730471250b0112fcc36a46a8a678de1d9634b0821d36ceed673aeb9b490b3620c5c335369be5d238c3c42487325525c66328329773019203a91551ca49a834ad34a8390609130f2c681dff0b47282156c3e740c8d05aa02515be6d69975d035efa9e2e3b14805314374384b73385595165c83d54c9ab1d2d348f329433afc0639035522c784cc78dac2402a745a090b06e1a415a919468f77a248224fa66429}
\pessHexLine{87b3cf2f2efab68822c423c1a4f893c18998bc746849916ee3bc424cd5f498348e1c7aee9f7269f889080fc7c54469b4c4f4399b2fadbc6625f778cef049bf113253f367ac9871035fa8ac2a983e41e9d29c8efaddcf58899c0498ee92f30534af54920c5a79531a9e124b5134635ab8955f5ec321dcfef6cfbf82b72ff8975c2bb8be6c77e3828f2d6831c92d823d17c612ec00e2ac40b7f0270751546a3163}
\pessHexLine{96031b8d349fc10527fa2587c3a308c03dc5b466a083ce6118780ac382cb093ae796df6b5ff71079c6c7b5e55f4a8f4c1448fab4924e98e14fe42f48ac196e7435702666ca0ebfe20b4ff57a304066000feb773aecb9c5d3109f3881ff1af090461a4957054375a195e2973e64e32fd1800e8bd349c12df002a53882bbe50f708ca0360916e04677c3051902a0747429e65f50f8c57353f33120a66a28bd0eca}
\pessHexLine{61ea8269874c73961d5b34263dac2803e5065bc3eb2ebcbe177ee6c15335c3e4939d6a7e5d71992e502b231204b9440e10698c2c6ded0dc2a9924ef98c84a19b0a43366899ae685b5653ae45fab2b2181d0e5f4cd23e1513610d62f00ae9af05f1e34e7c9efa443a1c3988019cc00ca9e40c3d2a97e80553660c123c823d223a5a38e7a9e45815192ef798705b7a0e6f2962914f9ed0e14bb7ecb3d8aa221cc8}
\pessHexLine{5dda000c14a1f1bcab019c1cb282b8ae0ce825109f0a6917251fa60c4b404cb5260889ae8afc778193521948fa11e9d2cc85c38e54738a4b34e1ed1ffed6f56b54584e418796a59dae8fd731f9df0d683874983604ec0851b96d8b96770f25139a1e569c1795903f20b105e6fb996d059933209ca0d2b1002aac68eb149f982a4db162ffaf19c09fce5d22848365a697945643ffece708dc05bb43a2fc1ce1ae}
\pessHexLine{ddee3e5c6d3247cf13e29c1ef7dcb9931ad5292ec59fdf908ecfb41a8b820ff98dd7b85f0dcdc7705a155660ed4f855d403cf535fba728737c7d788459adb52f3996a7d8a3f4e38ab01e6216f18c3ffa60746ba78f9f3ca939d9813dec2689b2db01b8fdfd9f806ceb63611bc4187bafa2f0e974b36bdc677cc48b1e2d03a136107a09657d6c3541319c73b7171b85154a5359321c769b3c9b16981bb10b2bbe}
\pessHexLine{8315f7ae4adb2fb39b81ce09e6e109ad5761270a5de2de1ee808e7048d53c1727db24d8522378ff7763e3aa89df06a8990c556b47800a5a871d8253f25daded91e9a6dc1dee55a4d6577e21fae048f13e77ce86ab207694a3e3a4841fe93b801051288eb812a29c96dd69829a8acebf4e4c2413f3e6518312d4149448d5d4385c8c87f705a7bc12cd67483c8d5bcf3a6c6f8e83b0a2fc87392623f0871b59c57}
\pessHexLine{f7af7ccc8430455c094a403f8ed1dbdffc1ae2d102e73a3d4db09519b8b7acc3131ebffc0450871336e8507dd5a3daab8d1f92ec8839a3ad95776bbfc7c7e051bcbf8316dd1b5cf55cf5c02d367dc311607a49039f8907d97fe4f85f8301c13153932cf4a3c6094e67924fbc544e081cd419cd825e246cb80456524cea8386c4d1120f8f3ae220999628b1e0fdcff594a43dea13502f5ac8c9067c072d82cef9}
\pessHexLine{dbdffdd1318f781045adfabee42bca09bedf5a8016833995e4cb8624e3ec76eb6260a541022be075def094e90cea39968747247e73ae566b708fdc47c0f22abac76513e1a5c2cef8febc1348c47bdd3c40651b7390cb00d6a79ebd9041bc5c3ea9d98e8a468b04031487783769fb936ee39b7f74633cb798dd2c25918a6f3b7ba01a2f03130f9b97e2307c6126a651a67ed3eead49bd35beb9f3f1823389b3c1}
\pessHexLine{57fe5e8486862681fff32f709c65eec2c8ac9de46a405fc16abc1b2634fa4b7326273cf8d53d593ddc2ebd7119bb6d283edc7cd7fad5c36729dd56907acaebf19df0199682da927eda23d6922046526a356223515087d751b32f0bd41563c3eb5ae913c01676deb2d8379e9f17e36352ffbb99d1753b2ea9d405c84dba75fb76ef64fa00bff3d2b4ea0ded30f6dff9a660183354ad8f86afb9567d25a29086db}
\pessHexLine{a1a9a621dbc2b8429fa1ccf769373ff9e85b76b01f7df2a9a7f8f69d7b8740aec928cf487fe7d8c097381e255325554832917787760be5489534f6922e3e9f454d34ac24996ea7e13b0f8f22e497703a5c36ac69b003651a6e93e08dad1fd644d7cd074b94a2369776ae16e3acb9205cbe3138b6964f4bfb5e032b6e11e26ce5ccb7f62ae18db0d20d6d446c6babc909aec1f15733d92b1f3fbdd8ce00257d9f}
\pessHexLine{c168fd6d41507a6268ed3ba87a8fe76681afeb358e39cc3580dffcfd8c65a81577fb3e54b84b9f1b2e54e1bf42f40e61171e6b34e6cda29d98d779f28a45b26013d4d8fa79153162f3b5bbd60b828d967d21c1438032dc63df7fe336e8db68e177bb26faff15d17ffe8a68ffc9c76d0df8e8a02e028da3bd6f4034fd6f3b1c6cbadedc98f59c7f843ec8b540d435385d35f85322b01c69a3b591f65e59b7a663}
\pessHexLine{ee1cf41c867cf3ccf303a7e3c1fac21db48b9b72797a31db797a19455c66f4bfeee3e5bf00504b030414000000080000002100308ba2160d040000a90a000027000000416e616c797369732f515241434d5072657061726564526f756e646564546f74616c2e6c65616ea556cd6edb4610bef329a6e8854412c53e142852b88014d7488024566c03016218c2921c8adb92bbd4ee523253f4d64b1fa0c7dcf264}
\pessHexLine{7992ceec929128abb68b0a1040cd7efbcdff47c9bad1c6c15489aab3d24ede5f4c5fbe9d1b6c84c1fc42b72ac7fc4aa415da481e825e6927aa80174e6a154516dd4237fc0cb5b8bdc0ec141b57c28f4747477b67af501897a270168e7f38e24f143d7ff65df43df48ea1e903012beaa6926a091be94add3a100aa4fa153327d7d27504d4b5b41845572582d5adc910a405a54d2d2af989180a6d00d7683a2845}
\pessHexLine{55c06fd84de0f50e03a15b4b38adaa2eda94a840344dd5b14f479cab5628271de5b826076d96a1b57ca00dd6200a87c6c33cb743ebec247af63c8a94a8d13682a299ff727939ae6e14e986dcbc67e6b69e728285cc7c15e11495c599ec1fa6d5521b4abc7e23367b962bd160e0f92055ae372f296acce772adddc8127a3832bd12d59a4c6f75de56c2cc8c5059490e2868ad325d37ade33b60b944dcd8b530d2}
\pessHexLine{5b7e5fc10bf8fae7df7fc0f53bfc8846c3ea667b1a5758383072593a82bd91d631368138af2037e1661245224d0dae874e5f22e6165e9c44009c11c4c1b043e56f27817d52a15ad24c3d0967db9fc7449c630126b0ced1300fc41cc9c8d301e2990fed73c2415399e3f330a7f1472a10ac92244457a103ac2afa01ff1e498f138ca2410bde56bd351dacc1fd60569e73a34dfe8e6606e28d1d7c24ec70409943}
\pessHexLine{28cfb40b339ecca0c8a78e4ac60f7752a69cc00d78b38b370fe2fb0da33b07456052185cb5a8b28e6a90726a1437c5446e620af209b529f0344c5188cc6943d73369b9e2db345a3e566d8d4666e7ad6b78ef892fe6fc4fe5529270347d89c6b6be20f19c66c984993ff35eec24f58804667d12e4aa14b4d3a5a2c6d782b6ba85133866cf69478700ad2a7495937914893f321bb8e655a16071c1976fbc196fc9}
\pessHexLine{d943a5f1f8fdfaf8eb10b2e10e2f0691c3d00f1ebd38ed20b7a4c65eabe09a6c373f81ae712992e41e82d0cb0719765ae45517791b5a88072d26f180f84c2ad73538c984a1f5fa40cefa9ad37daae42e78d1680b8bf1625e7a629a86920695c7ebeb5f5f76f7898228592a68eaf86477b7469beab3bd675b536abd3f763408fea111d2f0c39de9a648ca47e84b28705cb40a1c9cfcbcaf3477681dcc28f5e145}
\pessHexLine{314e7f81abff5981108c648ab356799d9ebcfed6f078ab3ddc5669ee81f562940c45dd6bd4e172d1129d0c48ff8279004e814abe34ecd663c5b4dfc0bd980e3826ac7f6b43a6d5d24ccd9246fdbf8f40987fdf6aea33de3aaf7b41258a47889eefeb4eedc7158e46fb7947e893bb675b79ef2f3f42d8932dcadc870a2dd9aefcbe2c807094f4b7ba566243d92d74b1d82073d96d8d340bc6f6f278319e0edd3a}
\pessHexLine{57fc7e7fba9516564c96d1b2b8892254397f0ffd59fa07504b0304140000000800000021000c402ebf2e0c00005e2b000023000000416e616c797369732f515241434d507265706172656453656c6563746f722e6c65616eed5add8edbc615bee7539ca0172577656625ff24b577136c1c270890384e5cc4408c35415123915d8ad472a895b46981202d82e4ae285af432bd08d0f4097adfbe899ea4df991952}
\pessHexLine{24456a57b651a44061ac45cecf993367cecf77ce309aced22ca7d3c48f573292ee679f9f3efce44926667e2646cfd26c24ad480f79f2e8e953975b4eb3280fa7228f82c77e1e5d0acb7af3d61bd62fe873712932190d634152c422c8a334a1744c798886a91fc722a32c9d272331a2d08fc714a4623c8e824824b965fd1aa3c6e93c23194d128c48e65391f9799a490cbe149a8a3f15348c123f5b910cfc58b8}
\pessHexLine{f4f462ee675132a128e121d6221a099e9e89492473ac38018752cd164b3fc8294993444c14e3a0916642bac46bcf13bdb015a4536c3e92601e3b8fc514ec69027924289b637b7e32520d57224b6f4dd391a0145bcfb0b46bdd7ad3b212f029677e20b4d06a32b5ac742612aa0bf249964e327f4a9fcdfd249f4f4fe3099d7ef461215eb0cc4ccd735fcb5649d6b22ec1a56ab117749fd67ff88b6359233136c2}
\pessHexLine{4fb382e87d2a9e167497fa6fd1fd138bc885746664bbd3799c47b378454774e4d0f16fdbbafad4efea1ad0a0abeb36dd6e74f9a31138b8d7d2fa16bddd688d8594d43fa25f35da833491f916ab026a10d31dea0f5a3bfafded1e4da8b9312d3ceadfa63e6475c741d3284d04c4d690ee47090e84ec25ad58c0fe4c64cfa264942e1e2af511ee133fca30fbdc1c0d7e3e808adea5f5b77fa2f7a2fc0b11e038d4}
\pessHexLine{49bcf15cbfbbe9f8a32447ebd2edf768ab6db0d5b66a19b7aa8d8306a1edfcacce3abaf762fcbd348d35ab231140c9b9f304fab2feeea73602caaa6849ebef7fecee5e419cb32cbaf47365da689a96fc79e21267b60787e08cc86eeafdc27135a1fa914196207cee50ff1e9da89944d198ec217629fc840d1363eca60ce9045b761c7722f28fe5f07d6c1f6c27d43714442ce19aea241aaf76e3a8ec1dc2715c}
\pessHexLine{5891214d74f3994bc77134a738301aae404279cf90ecab5dc2bc6fd66a2c74e5f6e9a0adf170bb71d03672508a788b76f726ae36cc13650b7ade35b247b374e1e58bb4f2505dc5836b69b4c03b6db79c61a520f4930954fbe555c1eeb3ad18d376ac1b698511ce966eacda04bf6a13fcaa4df068dcad41cb36facb36facb36fa682cf40c3fe459fa9cc25e7856894bcf1f8b2f11216981c6740aa7b36940b8de}
\pessHexLine{367f3e522f4f59ca30fe6e6dd5e61e760c29dccf31d903e5217e745e2c4a27b19729b99a194d04fbdcb15addda8e30e768b7033453803bc6693cea1cf7009a2d23e080285f19299b1d28de3cb58f1ee13f57008978e2024d5e9c330f36c82bd0e3714fe023dc854b470f2e667b1a0f61f819e3b85b0a0b6987091435c4a1f9934c00412d80552a304a6f023a0c8805dc9710e4047c04300500d474e8c6237b98}
\pessHexLine{937174bdb96bb7437e3cc7610ee8456155fb1ebd1dae768d5f75a8cacbc493a6b15743ae1956d79498d5ebbf181aca894528df29961dc42a2eda9f31dc639400b8e545e331ffb9d359563a70c3241857dd5af962e8ade682b536cfe6fc7ba6e668d904fb8ba666b0c71b29bd82d9afbffd734987e825c55591969648d5d9b10685cb1ed5db5614aeb4349a361c94dac331bd233c41176b686dbf031b9a7671d1}
\pessHexLine{794612d9113d5f7ffb47aa39a428f94d8ff0e0d6bdd1f959c934c35ed291c0857353415089a40aff7a6c1af8ef8ae70d57bc7338a1f0fc97ca1d30fa3c7ef04ea523d8ed117663512c81f4d49ba47e2ccdbe2a76dcab02e71ef3d00b835e92b206b3d07a141b4f9a7b13609270d1c0db9fce7376143a03e8ab0c403dbd45fffeab7a521219cf13f2e8e41de0887bbdf50f3f1df5aa325afff00f20667f38ccc4}
\pessHexLine{6549f8c3cc9f853c97d3c32886c36e715acd494f4224fa489eb119c973ef1e2c10f56f1fd875aaf0767e347171f8b1746574250efbf55d3d8cb2600eb706126d550137d139760b479b36231930b915330c792f13e328c109ffbc63868918265982e23cd42792b94f73c63876abf4174ec11c9400b4befb9a22a326368e05a1ba492d133e0e39e2c0f32c021ff60641b4adf080d2a998f80e450ec9d2f9fb924b}
\pessHexLine{1d5cd7e88c6551c158c0cbb76ceb21bf7d90a553cd29d9d72b1058d88aad8512a9d80a861ea63277031fc1932db63f3860ea87fdc3bbfd7b07361e9c1703e7700049fd5dd1597ff77bcaf7167aaf40dd2d5c28d7f838cda67e0c9647f469e643049fa423015f399de52bc40f91cd328115b80a534698cd9c2f144df75c40bcf6677360a88ffd553ae77d016c311fe439eed097917c74318f2e5db99a42ef6bd1}
\pessHexLine{f955a9e54e2923f0a614ab4791cbf0e5982dfef0fae3623fb5c9dddaf43082ec4fbaba64958318dce77e868489dd850d9b3696dfcac446a8ad8e05b3e50ddd8a83b8e7ea85ad1d1b31acf16eec5d0324bd78413b205d3acc7dd82e9c7738ece5bdd0ef85592f4ce1bbaff1921b2fd7e2bf6baa5a6eadd374110cc183365c8eac8a32f3f4ae57f2f4ae079ed0f9af7f9a98cc9eab0df072550c8e0396c83bc8c6}
\pessHexLine{7189104279c6983f1c6e200a5edc3cf31389b8af3c1317669dea3233a6d29515981d20c0020d01fc5490e010e48c997341aa91a00faba9388ea206b6343e182ab8d012daab3176836b7c4a1320a4e775a923b4cff0373ca3b9e4927398927d54847547a74f85abe1d44996d56fae5b9731ba200a834c82783e625232c8fc3c08756559295b7b22557164de906be958beddcb29073a3882a9df39ecdfbdf376e1}
\pessHexLine{3e9b75a10a7af094d9b7ab6089c84f5af52480dfd60c9563f751a9aa4231badd11d2eae0076393982f04383bd56716029d55ab105f5d6860f0bbb2fc7061f05979c5f02c1a61ba3d2b11c48299ff3802d8362550fce80a6805117ce0331bd218f242d3b8b87f72e1d08c6c0de7b4722ca41b8b64827ec0bb8129242fa07f4fcd5e0c03096d5888c53887014dc2bc8b9504b08d6b3376731f050f8ac42175752b}
\pessHexLine{e20e0600d84589ccfd2410db5c3dfef2667c29db3102b65bf6a6574d0ab6cce26a23f04d1b18b335d5601876585b25a3a1be4ef23428fb8ad5de9cb5edd370538e930ce8a42aca1ceb173c0f0e24deca7cbf13ebd93e521baeb20cf5af53c77ea5415d53c9b14ccaa4b5d4d42b375991cf74ca4cca14263dfdc4773ccbfb27c071f68a7fac8d5fbc76d2504f1af2249850a0f6ea69efc0ca536ec49607835b03}
\pessHexLine{13cca8302a33fca43ad08c843b3183d97c7943721e04670f94db37f38ed9064e5475164912ffa8835f7ff3b50a103ab574d4b346aa9b2294c91f8a1bc3b1b2364a952796c8d716fe4ad21841983d6c71edc792667fca5a54f3a04aad547eaddd66b7b1ab44e24b203eba702a576b1a0eb3da406a5d26b5b8a1463137ef471376676ad279974ee963662f6f3f55d7931cb55c91047ce96877b3e1b4ade1f61dad}
\pessHexLine{2525d06c1d54458eaf61d14173d1f6650795a85d0dc1f5e57ab4996ac2b0b55598a93b667dadeb55ee93aff1ce25974fa2cb343f0d02212560a08c4673f14cb0fa4ab5d9f3f27c12e35976a8c56673c64d34c6ee8e2b6aa2329072cdf537df28a2550f68bdae33eb3bd6eb3b7e964f5804f991dbefe1bf818ef5d8845582477ea9dbeb06692b44796d10aa99aeb6c1da9d678d3d45e3bcc9b4268ae673952c9d}
\pessHexLine{589d65bf204c53295a88b69204c152078298337038e35a69ab286c69bcaca16aadf0d4c903dfba5440b6aa7e28eed7dfff0d7a696a4be115eb374ecc6609713f97e7f813063e26ac165e3995c2de4d97ee71694f39edc72965ea0e4d72d531489351c429b2440a32e5b4680cf7cdbe1a87cd77f2251e56df8268f72eb77d76d715421593840cf12e744c7b91eca51f9c992a777b43c8b2e7d5c0fe2a57bb976e}
\pessHexLine{dc26bc0e2ddc64ab5192f35d5cb52e8bcdb21017f5bba94527282be72ae556fc73515427810c40c20bfd42369784150c101b1850c300a1ae86996b916b02ad92e4f14b309a5d4358f3b51f65edbfeceebcd6c33f6d911094dd8422855e6060181bc7bb3dc668090fcaf88a424b155636c94eb349232576ea10dc38d0aa1e43110cd6621f7f4b2c7391a84cb462a1621ae57961a04c4fd22a12f1487f0da58a90}
\pessHexLine{1231588c2c082a2fef0deb996df9b1552640122e209afa13fd09d72624779abdc7d1fb9162ee1520db8eb8acd47d733bfc7a405685e94569cbcd1ba8d6a925f6b25f13f47a595606ceff31e8ff12062d1220f5e104271185f4d4bdc7be325c96f25237bd2f7912cba6fa6d7d46d2f8cea77299a8bfcdd14c701afb8a6b9735ff5ab2bc19a1ae29a1e53d0a9767a54b5ffff05321578f1474a5dafb401525309d}
\pessHexLine{ffdabef5fc0f504b030414000000080000002100a6f1a30d7c0700006e19000021000000416e616c797369732f515241434d5072657061726564536f757263652e6c65616ebd585d6edc36107ed729a628104880bc69823ea5750a37709087a44de2240b2458085c89b2684be22e25edda5b14088aa268dfda02452fd09bf4263e4967486a45697f6c276d011b2b51c3e1fc7cf3714851cca4aae1a864f96525}
\pessHexLine{aad18b97478f9e3d577cc6144f8e8a592e5211b35ac8d21346f489a86aa970301f8d4599c8e54b1ecb0557979e77f7e013ef537824711aaf39ccac9a8394c538052ad9a898832c81e19f9a8a5a317509cace87a554e7d58cc5dcf35e651c72c912ae42c8d994e72855f11a2726204a94ae383c4675822b402d65954a55002e43daeb8c0b0572597a8a9fa2b5283d8271ab1c1879553709af2055b220718865c6}
\pessHexLine{152f6b5c549e3733b40ed7e7698d8bd5a835f42a69d572a5a4aab440c159d5a07f764d489b3c87338953a0aa59cd47dec15dcf2b59c1cdc2cf8f4f4efa01f63c39e3255431fe24f0b538fd76c615c35855e6c38b86957553f4f2d00e1a1dbda1e38b9857d5f1058f1b77f8094b58c15462743e67b886c9dc13962f300ace489b4b77ec843315678f848a1b51a33fb28c31c34dcda639878ac71a1cde8229a147}
\pessHexLine{be9bc303b8faf18fefe1dd37fc2d5712e613e7eb6b78036394787539e328f218a3854ff07ad23dbf719ec713cf63d3a9e20b406b53f0adf6001e1cc2d752e6f0f79ff0f6994c60deca8d459d3dced9a923ebb72bea69bed634a799a421a087b1e7253c0536c3102566f602e79c501edd09e320e886d72bcd711c357b8018286105870f41a4b01add1bdd276494f019f01c21bb009f06ef85f8ed7e80d92f44ed}
\pessHexLine{84c9751b91e7cd9458d042a8422a5e38d645553305bf81dd36a22dd073a78103580470e80ed298f3baa0e84c2f8d1bfca286153ec6ac428c64b890f1e7cb2f1e42855c00efba99618669da6265c1aa6a6f208d806b0259a8473b639a329579a247f14d2dd7611a554d11cd944c227a0b61eb30f8296932897900fddc53a6ae7efe0d962144c1649ff69d6ac6a4c370dec5a8441a3a9993cbab40ebd39192657e}
\pessHexLine{d9573bc5b543275221889a47b56ad08bbeae6885d8d0ae21ffe9b9b12cabda0ceb24931fa39421be223eb73a489b1e42a4a160c4926462109e6a30900b03f49a78a08b3acd46184957240d3f5e1035fac821e72867aa0dae7efadd96cf3e6d84251a5dc19d3ba015e802a005ae017f0b27d786c8587f73437480fc8cc67bbe184b106a142e32d71a69068cddbe0e2cee386d582391a6234c67b60a46f74c80ec}
\pessHexLine{16f0e2f12bd4f1ba14356d681bfca2d52183d74f694bf1e9e9a538cdea96a071fac8ee6a7653b3aa82aeaaba9522840de2697b59e9053112673605f8d8852ad0206e8dd2b1711c4072f2cfc2f3204ca906ad3df4c127d0d704732352934800e7eb02a5a2e914856b578da5e65d3b6c06749da5b9b73dc508f13d195eec60dfb53f389127cf34ad6c643c40070eb518e8aa6f8314eab76e41f3be243085561c88}
\pessHexLine{d0b555e786d1372bdeb7e1d3900a976892e6fccf3679ac35711fdf7c1819f5384ddb6f796d0f0f39ca5a74f46831ece527d4a5121ad6d1558115b2414434761d316da5b4c97531711c4152ebd8b1e71272dd70ef4ccdae59dc0a42a9d9150f6f8b969b80a34545c6165c6faf69dbb31cea4a1dd3c3984ab1cfc294a7a8ab0dcc94e530abafb779db78bd7355b421cec28dc26b03bc19be79da92ef6dc3e7af89}
\pessHexLine{cfe51ab3cd0f03ed124a9bb0709d3ab2ce705f1f3aa74ad30950b38e5bc919441d883ab1a21840ae402c54ba1fb4c34d29c839f306bee54cb38fdf60dda55ed7c1e7900687144e7af9051d5a3ab2352d53b499007dfed129b05d55f5b1fc38c88e8f0d7f815dbd3e39f8e6b855e1bc6b5285273da00dd31ed02a07d18780157959146dbc6706bcab0141e94ef9fe4e565d39541adc96450744e98604adf02caf}
\pessHexLine{dbcd7fab05d7c7075bbdd6bcc97f6bcb7029039eccb422b1e4299e110596f2ba1189bbcd813072f5e30f08918c46af7e7ebf0a3716886981ab5ffe827bc10e801914edef747c1f8b032b22cf79f2541fe221862c0e460603dbe368bf763542d70907709424c0740f6b22431700a9284595e923b7bd5258622c65534382a7fd464d45798a1b4dd55d288c004fe22648f66ee2df0f8d69353fe8d0d8616c4b1229}
\pessHexLine{7418a0c129a96b9e5a972c2dfcff7ed975dbc81a7bb71ee4a8345ab9b005d18884b04a10086ac19370787e9c6c71555fc2fc67beee3b56eff0960ed2bb23d09ebd5dce7c7df5c37bf7cc3084c58d40e1b60f5aa1bfe7704fe66c0a0528b531bab0c004fd6954cba7a2e44c1dcf1bb1c07ccdf4f543a4f7bb3863e529b77ede583dd9d2eed2573ffd0ad88bd04fff82e3a320a277ca06e53e0e27f60019e76276}
\pessHexLine{0371b80b9f7f78190d76e62d78a2456c4de14a8316925f707269631a385872e8d574aad7ef6fbe0bc46db43e4cedfe56d4b4461d0b6c827ba2854d67a5fb54722c5c77a0e1b015ea37883a162aabda523591fa573a78ddc05333e2c67e783d75cdf1e5d687bae10595096334686f13b1687b0ff45d3f72dc26b9dbb1e6dc9c7f6801ec9149f38eafe77bbf2ecdd7af224cb55d73d8e90e81d2f5bb3d0cb842bb}
\pessHexLine{6ec3ae3944164dee5c857527c2c1251a8a4d7a9d29cd43a7e847a65129cb929f464a5fcad86ad7e946700f3419d13e2002bd87974c21877b1e3a41ffdbaefbff01504b0304140000000800000021009a0e729bf30600003615000021000000416e616c797369732f515241434d50726570617265645461626c65732e6c65616ee558cd6e1cc711becf5354908377657249264600d1a601d2322d03964d5ab20c}
\pessHexLine{58a0d7bd33bd3b1df74c8fba7b48ae8ddc8220b9250172cc2d173d41ee79003d849e245f75f7cc0eb9dc351d1d12200789cde9eaeaaffebeaaa6aa1a633d1dd7422f9d7293f32f8f3f7a72666523ac2c1ec9dc14d2ba4c45a9c7ca7963552ef4e46b5517e6ea23d134b27826665aba2c73d24f4de395a9a912d75fcafc916c7c49bfdedfdfcfb2bddd5f64bfa427ea5ad50bf2a5a4265d424e548d9696ae1484}
\pessHexLine{7947e4be159a4aa1e7bb9e755361c5152ef8b42e6423f15fed715c557257d4c5ae1633a9292f8dcaa523d7c85ccd9741516e2adce21c2e29a229343796a4c8cb8cb54fe819a44ceb9bd6931657a4ea5cb705b408adc9b579d9a9dd495b0c7e268059cac24db2ddbd2cab45255d237249671f3f7d7ad381596680975c8e1f059da8c5178db4023e7471e3bc15b56fab633840cde1d7e0bb47b276f244a5c5b15e}
\pessHexLine{c0e5beac3e03be9b5f9e8946463d6758d91892c7425fc28027a668b5b02756d479c947cfd4a5f1c7396c71340c5e92bf2b9eb5a9d9836d8c819339c3cbb24b6155f8f2e38c5ed221bdf9fddf7e472f3e97df486be8e5c56a7fa4e5dc93558bd243ec33240fcb8e69546844349e1c67192279293cc23e9b597949e176368d0e8f32a2b01a3d657fd3405f50318e574cb4ac17c89d77e3deead78381f642ce094e}
\pessHexLine{8aea6a8ddbbf36b6882adffce1af088e7f2e739a41676dbbdd78d78d6d40221a295670dad6c125934febdfb2732ea179e8c7e0f2c9f772196f7939ee0edb9f753882e84f9f04c7fd1d38d9ab2b6fad3b073e47e0475fc4921c7d839c6035d1afb6ad9fa6c2db0efaa760119c59db88cd4a511c7b4485176b8858d88f5752768b54d4b739ba633a2104415966965d3a69952e686620371795d20a296de69407cc}
\pessHexLine{431e08b98c72063dd4ec035e641d15edce413d20888e91e6d6542c8080e5a69496792711899b108a9f932a68ec5df9d69955b20238e2cd9ffe4103f371b8e4c3f00fefdc70c57f312507e97818346dc9b81954856d8f740d8b4628cb8bb5148013ca7b547702df95f59a9a9099314de8045c80501a2bab80648a8450452ba7f292c3fae3eb575c4dcb4682cb4e55edb1a2d7af2ea03dd5d1eb57e9ba2e3b0ef1}
\pessHexLine{2944f04e9b81be12f67b48c52f31d6c6e8ce53a3377ffc0b5934963905411b7372d4b9a9e9d2703cb992c1a891339524f8456a27697f4c474111513391d7687b90987346d3d187b4417987dd6f567a7844b325143b347d32b55ed28b0469872d4d57ed109c84863fa95a3d756d758113a540c694a8ebdee8ce56ceb05b481820b4341d0e4f0fb6c15b373a29b8a5f7befa92bade5a0257389046d2f5c1fb1f06}
\pessHexLine{07243f4ced15bd28d9465e24cb61f514cc124c477dc0513736ea85253bd7d84436a1337a9ade4fd006c1bbe104b23b0545a9be44cbd0c077fa81474b74bb404abb3ca580f3d626ad52b80cd34d98051a6b666206c6f44b129882a4409bfeeee1c3bd038c6ddff12701b5a06aa4976b6da35b478b1627030176153524c169a7faff8d0c1366a9f9f2f76e83beddc092f457cf213c14db6051790eb99761f757f4}
\pessHexLine{edd6d63864e551c9cb7dfa8009302a3ac587d1c7d71ca2336be64a4bd4740c58fc7a6a5aaba4e5d2f60a9369ceb931426e810730d3a6827eaba1817b4204c806f5d03ee1c4c2ce49b2f3c1ff0ed09eb61f3eeca0ef11d708431d50d28afc0237e5466be5426778bb292bf25bba88b8890ec68e0d9d2fb4d1befffd1405e65a38c78f3bac412214f2f8684b0a2739c152db8c4b72f966b96465126c58f0fe4302}
\pessHexLine{70be7b304e676dc4bc61b2ec842c0bd9ed421eaf187d8f213bf6a355bf5d451cc4d9b7bbfbcd289b1b5502b530c8acfb6292d6a253308a78097c03cb6360b9be46077bbf79af4be66ff973dfc4c33d876bc91e8e35930a8912a1a49b34ea4d588c548df48a59d3dde1d7f5a4ecaf73ea07c99c1be7ae492ed01446abd630ee692fe5646ad9dc8c73d3d67e7a05597711adbec6104f9f0b3f69ccd554cb29ff88}
\pessHexLine{4046b325cfefaa90e3b81ecc38d07cf13ec1e70b31ee717df5fc9dbb61b17511d566cc1b71eed07f0a1a807a6ce7eff40d6123c0076f0d6f076df9cfc46844510cb196e73d92c6e0927b646547c807c39c628e47d5846cf2b1580efa598f8d8b75e8077867cb699c8ec2df15e2c9b0f1af7f0ea7d692a7432fa7deb67287784e35b5bc4820a211ab477037b44cf9cd37bd5d39dd9315153478c072318d7b46e6}
\pessHexLine{d44c6f520616c68098d81caa904ae8c5e8beb1cb6d013c17303f22fe415a7313f26074ac4d5dcb05f1cc8f9991a7fee4a0d5387b9b8cba41925efc6c464ad7f583fe638e48f7f29856a6362913d294bcda821d98729dbfe069f231779a52d40bb99e084366894c93de353107d2e9b69e1b5ddc1839d395ebefba8bc16d7735ee5b576481ca04ff752dcb645df0bfbbfeacf76f504b0304140000000800000021}
\pessHexLine{00d7e26faa75020000b00500002a000000416e616c797369732f515241434d50726570617265645461706543617074757265436f73742e6c65616e9d944b6edb301086f73cc57427598d92b80f14015cc071db55d3ba75802c054a1c4b44285220a918eeba8b74d9456fd093e5241dd24ae3380fa45d18b4c8e13ff37f33926c3b633d4c35576b275dfee5eb747632b7d8718b62c63bdf5b5ca0ef3b261f8b3c}
\pessHexLine{e51d8a136ecfd132b6bff70c66c679304b287ba984d43594c63760d173a95140c3159d717dee60692cf80661d518855029ee9cacb8024f9239eced33cd5b741daf10e6ef178bdb7919331d6a38935a981595db85524a85eed6d6cc5ca0e535deda9ccb0be3e11d6a8753551b2b7dd3061b100fa65585ce6dd45d458b8063597fee48c71beb18d34657a6ed7a1fd281c3ca4ba319bbe056c69d44e1d2839575e3}
\pessHexLine{e1083e4ac271f5fd570a895020c8316d86e7406b0f4ec97fb5812d085265ac7040fe223ee2a8c93cd7e1a8771451ae01c9d19ad2725b35e03c998bac042e23b8a17367c69e43e21049ee08a2bb64119fb6aa8b05a5e0d34d497034610057973f41d2c607a9c13f87e4c1b9c8bb661d1b1673455912a49c8a90c026b54cf343c84815e0893a4365f6aed098900597618286fbc7a62736c9caed801e106fdb52e8}
\pessHexLine{03fa09bc3c3838182d5aaed4a26a50f40af31590821882ca10d48549a02474902bd4354d30e5b9ef564ad7fc2849de8cfe8666e3f0dff56deee437cc5e8d923257a61e678769f6e2301d95d94de876e0eb341b33466f84b1d8ee36b328375e9fded2487d77247643e11af0d58fdfc1c71db8d77dcdee72bf6e551a88956bca474dac62da22ea85512ab646e97fc5a3240419873ef02a1416b440b2ec350d6b01}
\pessHexLine{93b7f089fb9c0b118e6879cadc16ab1bae0f8f6f3a64877f957c6c92d381d224f009f0c0d1579631d422fceefbdefd01504b03041400000008000000210038b0e8ecc9040000a015000029000000416e616c797369732f515241434d5072657061726564546170656445766f6c7574696f6e2e6c65616ee5585f6fdb36107fe7a7b8bdc998e23605f692d50582b64107b4411a6718b0c0306889b6084ba44252}
\pessHexLine{b2dd6d4f1b86f575c09efb3260db27d8fb3e8a3fc98ea412cb7f92c85e0c0c6d8114227577bcfbdd8f7727f32c97cac0b1a0e94c73dd7e7b7efcfccd996239552cbea0398bbb8caa2821e4d1c1677022d584aa18a88841b19229cd4047098b8b946990024c821b346390d338663168a78cb223ae0d536d7281026622411b3a4229c5336e78699573a6a861d60855036e1455338864c2141306b8c80ba3db70f0}
\pessHexLine{880834af731a31387bd9ed2e3b4c089a11f0b6a0c214d97196a77cc8236a385afd868b584e9ed31c633ae3a5344b3b17746043a86fbda2293ae62dbe6042b3e374241537496671018fcbcb298b0a67dfafcf195a605342841491ccd06b6b187188ac10219a99becc9d4246a7af50c70c18351a0ebf786cff115252c59dce77577004f39f7efb012e4fd9b74c49b8ea2dde06291b1a507c9418147b8df05ad916}
\pessHexLine{04710ab102e3755b84d0c1005305d6e7732ac670d471cfc771ac98d6105c1d75ae5a50b3766d60fefe470270c20504f89f99e5ac1dd9e4078dd45b7834a6b7b4398dd9100c2abde0c3618194097cf68f2a8f4b7cea1a2be84c7b20efb20c47e8186ca563c31e1602a6d07986ca7ce819f874da7ed23e6c9734b5d415704a2d1baf53394c7ddadaeae6b169f4cec1c09e881741e1a15042306d1f86eec0d06e62}
\pessHexLine{1c76f104588a989480a491781b6ad946dadf6088ee49c5b23a8e7d33e1d183a1594fd00636f843824652650b3a1810423e98a16d44814d0dc607b8ee4754e3454bd0cb950ce0eb7ffe06cdb31c8b403a83cbda596112728301ab8285f7e6a81f49a5f0b1e7e262531a19ac2462a44e301d8196858a58a5584158083e942aebba5755dad67386502d09f633aa7595c49af3cb7ef7c85a0a7d6db4c97943d598a9}
\pessHexLine{ca89cb532958969b59538ef9f802e56ef5e282df710902cd58ac2b6108ba6eb52ad8baa16f92a2689ccedfff6e65da29132393a09544d97d85fb4e6df1a2ce446f625736ae62b4896c2e701f51c5ce9db4ca5667c1553581cbb5fc547c6a640d314378828954f1a96d8487ada545b831ba073d214ff0869da43cf7bcead9d67d00b6f16a66398f6dd98a63558e648c183979d7d26df7ae180eb592379026b96e}
\pessHexLine{f76430035508c1c568d1ec7def46518d15cb6dcb3c979adb76aef008d7b76d1358c4fd35f6d9ae4fdafef8fb9f0be3b62d86ec4adc86659590f51a728364df2a7e25fc54f6911593aa2a6001f7c5fe752dd46013ab1aa0eefd82ba7e73dd9b82819311f6ea129fa2848a11db23013c8ecdfaf48e95b0e53a775507d7468df096ce75b76d57af7a7753d7297f22dc3dafc7fa3f23effec84556bcdd43755c22ef}
\pessHexLine{ee540dd7788fe45dee5e0e6abd1fc6557441e6c0fce75fb7eb40db2ae049dfc3e3b074b3ae5b8c3f3ff4cbed78355e23a25e7e6d7bd72d13c0a782632de0db906b5a02c6f7cd02bacf3f9e623ade7108d0f7a1785b11bd5f11e6bffcb16555dfa7378b7a1e177e661fc3849bc451f19dfd310199e83f84e71ffeb49fb77dbba38669585fcc3ffce534741145688127fec71200393014277bd44d79122a9ea0a4}
\pessHexLine{3d9427ee357e5c6bfc348f8c54f0f4cb67b5b6b2fa49bf09977035de5e05c47219df3ce7361a3dbc391f3f06f0309e210ae1bda34cb3c98889d8fe6dfa41f35f504b030414000000080000002100f8a50c66550700007718000023000000416e616c797369732f515241434d507265706172656454617065644c61772e6c65616ed558cd6ee4c611bef3292a374ecc9d5d19c945b10c6837361cc0fb6349c12e}
\pessHexLine{2208448bec19b686d3a4ba9ba399750224766038b724408ebe04798720c8cd8fa227c957dd3d33d468b42bedae82448024b2d9f5d3555f7d55a49ab68d71b4af45bdb0ca0ebf3ad87ff2f48591ad30b23c52c544ba1795b032491e3ef8093d95c276784017ca69692d89695b2bd795d252332257491285eb444d45a39d69ea1a7bad14a6a8c816952cbb5a0ee9c1c3448ba9b4ad2824bdf8ecf0f0aad524695a}
\pessHexLine{a9e9ab4e68d74df7d9c24815c2a946d34ba5cbe6e289685b597e21ea19ecf6978ec4698da55f4a6de57e3d6e8c72d5f448b432a83cf49e7c369745e7b585fb03090d721eb6d802ff4a7aacc6cf5b69846b8c4d12dde8a299b69d63f5384fc1d24962a5cb9bd66b9a8af91750e64ea57096767efe887f92a4356a269ce4c034464ec9c1954327dbdc16029abe7e45bb74b468e5efe8f873a51daee8d509a5b6e9}
\pessHexLine{0c4233c3d343c7f2af0694b6b87b4597dffd951e374d8d058185cb3f7e33a0dd84f063a197a264cb4f2f7fff779a0d688fc2e5d5e7d0bd47a70b48566226a982ae96f3fc79addaade2fda76b61a251a7e5dcd1dcdf14d86349b2329ad327bff894ac9ab6742cb395f809369a0b3a6677b22a0b0e1dc8518da8e6f23c6b66d2d402119a76756ed4b8722cd1b312347af14d61af5be97192cc84513e595f9ffb28}
\pessHexLine{fd0d117e267f234d43d8b57a9ad672e4c85bc1b62f9575bc17b12d6b2a0db9203b60f03fa0a34a59521a3040cc2c69201291ebb41a35661a51fec043a95716438821ffbe9048e83261f434a65f3885d0748ac231a7ca196116bc8de40c6094da093dae43bd552405caa801968cafa1528e3ca0ca5f07177ee55d4b2f643c0eea6344e71e31001750e53d44a150ca25b15f96864b383ddfdd3b1f502f12f1f083}
\pessHexLine{8197ed412c80d14b87d2798330430459030cf63ea5e8d37cb883df8ff1f7a7cbb81d0640f2eac749b2ac935694255733578b184b9b1b683a7ed668396ddde2b6fe9f78a75323f484eb0c32077cf9069f112359dab899d2437fb7b971809d417355636b595ffee91fbc67584b3d7615b45486d70dd6bdd8fac16409282f7e1f990a9ae7f108b7c89217d88cf796ade4c318e283185e07de169170c00163c09ba1}
\pessHexLine{6d40e0d45e05433a1566f29211ef6da60c230118451d14ad3fa96431d9663638995e34a67c863e433b838d1b98cfc4603054f6b0994a442f9d22ec93e0d27026c0ae1e902b9a4355779ef4b1692c351a43ad5e83687032ae4cecf82dbd667201d6cda8f6f7b62b0a6c57d5d27366bdcd40671b0b79d1180386786b02003da0ecc63306e89f2ef2c0c84cef934f56c7f30f7ffc67a47e5bab82293bc67937b6c5}
\pessHexLine{c702f3c06d01d8cfce7dc3a96788422efdc138a3e856d710c6cdeb1ac67a3a6e42db8747d9a4d7367bad53ac161821aaca004634b3dcdbac401e27eb0da33ae96d7572bd2f0b79ccae8e185774a5a70b822763cef1e4a31dd0d31af04b1b4b0b4047cf44387995ad9d0b2b7d8d2b5dd03b19dc72df470c55df5d9f6bee79e87e807f33d6eaf57acaccfa8365c0d672a89c0a87b1d2f28644f00cfb7afd6cd562}
\pessHexLine{43337555d38d2bafaaad30eb223c8474491e1808489faa39648d28d5dcb7d7652f0a7dbed78b96b3efbbf6a3dbf6983bf797fbee2a7174596a862367b87947dd51a78881b805c5845655cbc81da825b7167cce99bc597a25eae5eeecad17df04c2bdb05a0c727696a57e945c1393c81ef5092e26e36c5b075d37ca70d2a760b8406cf30f416cd1c5798fdb5616cfb8b2298d63305c5e715ee907f746d78bf806}
\pessHexLine{70adb0ded0fbf2e8554ee933c180cf0da67eca07d9d6f9c5cf8b5bd5e4a1735ea5a7339ce34bd69a418e23ceda158a1cdc14477f9086694ec5a902a52cf85d5750c1010465349de3d4a20cc00778f1c57c8ec17d39f3870cac06f6dea1311ffc7768e45addf210fa031293bc4739bd5731b17078938a66df5a251ebd9c3ec66f7a20453db4e7062e0c7699a02efff0ef1fffb5d41c1302d5772e59ef14d45c7e}
\pessHexLine{ff17ba353565a4461faaa8d60383cf329a90f6ce2c997692d193068d4dce879aebfd9cd278dcb730c780646d253d4ab635b6004514c4ff5e53db06df4d3a8e957463d8a386bd3ba635925a88efcb40bbf7c9a2ec5a24cbf7aa2e3fd6333a70d24db0f44ba75739884dcaf73f84fbdea0ca4c7d5549aef42cdb586a46ac37f3caf9c38d95f528f7563c5fe32dc4e5bad15a8ec1d90c994e8f9ababc9ec4cd46b1}
\pessHexLine{bea1e3c90909e70f163f03e55bdbc8723ebb3129a1036c9c005e677c995d7ef7e752cdb839e09cbcccee8ab6850728402bddd07653f42a3d36715a56fca913c9cbd7e7ba8299c27f9b7cde5b8a1d10a6a0d2eb43fff636f91a453bf643bfe501b6f719ad671f2eae06676e3a7c1627571f595743b091ae33daf6da958810f29f947a4d2d114cbc4814f69e77c23834800bd00f4fe57e6a1e8501593a81d6587a}
\pessHexLine{da86613cf5e3772cb29b46e7c8307573016dff0724130cfae371bbfcfedbbbf3c607ef084be64b777ca53efc19e11cefc083cbe2dea89e75137873e544359c1339c75b59845a6ea3f93ca02249a42ef977db27feff00504b030414000000080000002100a5a78c76e30b00001029000026000000416e616c797369732f515241434d507265706172656454617065644d61726b65722e6c65616ed55add6e1bc7}
\pessHexLine{15bee7534cef76a515233172d1ca550a89b2a100b1e3584612c45089e1ee903bf672979add2525b9017a5114ce650b14bdcc4d80b64fd0fbf64df424fdce99d9e59222294a4e53c496cce5cc993367ceef3767ad47e3cc14e22895c955aef3f6172f8fbacf5e1835964645cfa479abcc8b58e6aaa5d71176b358199516afb24226add6473bbf10dd0c0b72258a58091916a54c44218743158931f113d3cc44b9}
\pessHexLine{186486298c2aa44e3119cb64b053c87e829572acdaad27328c45a1cc48e89c18e98912592a74918b6c9a327d207285a53a8dd4a59069246414199583dc8cda62e7a3562a472a1fcb5089174fcecee6456fb5b2b14ac517a54c8b7274341a277aa04359686cf28ae4f80a82b20a665f1db15df915f6cda65d391eabe8859e64c5dc08afc9e7864e65325918ea661365e410f2e1ccc6ce7c29131dc90212f23627}
\pessHexLine{2acdd5b1760f47c93033ba8847afb0c012e4213e2271ac879f83872c3293b75a699686304469359aab90ced56ae5aae865633ee3485e9e2a698abe9250e9dea35dfad36a4da4d1bce6dd853810377ffcebb7e2f573f58d3299b8386fb5c6464f209b88d44084595a982c49f86483a706ca16efbec6aa575763f5adf0a6399e3fd379416c7ce14596219eaef174a68a42a7c35c802cf25b027fbc5c259014935f}
\pessHexLine{8b9b3ffd457c6e25f588bd75c9936c0477e125e2c207a74b22f6c501afb72278714dfe958e8ad8518b6b5fec8b3de13d05837df19fbff1ba432c4c54011f82aef0b596e1d26f0f557122bcdda09bc83c876b24ed30ce349cc9737ef63c4bd5685c5cd5f2805963f74f89a73d9fb8b63bb4f7dc67270063cfd383e6863a3fcb461c39a9d8152a81ebedf9c1a50fc608ad1df12a26531235ec3dd0972a72117351}
\pessHexLine{2a73859080e78b5472a8d898dbf946207e1335428cb26b3f6e9569cd026182601a7020c2ab861a310eabda90762a318a355ea6455686b18a38ae6e5bbf91319a3ef01aca2ef024be3eff69fc61429c0af250b26ef538b3f309d97866a26e16c19cd383c3d53ee35d1c1c5ef89515bddd03f61f1f9ed4111f13d76c48bef18af56d1570d20e99ef493b7b1bdc7cff8fdde0b92cdad788a15e82f81be0df5b5eda}
\pessHexLine{33321daa7cb6717b4ac337dfffd3e96259b439a1ac9a7c3169b560ca0c265b6d9d5e9819434afdf1ac14134974f3dd0fd3bc9da87458c4fe879b8e59aff6b1b9938b8938647a616bccd3448f8537285371290e3f115e23c4fa48b1764ad29491d35ae342223a65bbe35781088592b7f4afc03b9688a958a76f20e4d332e574dafe347da36c61dac43a152b81c8022d6443c82a1e5097287074daa13932432bdf}
\pessHexLine{35c977ddeed05fdf1296e9204ba2d55a0189998ad7b73db2367a8ffff23978931e2b6190f8e72d61f7171d3c614a5d425f3488e5b98871ec4a89628afa8399df0b1419450c72e418f17a890a025419922e10f139afc829bf91e6f9d8bc2e4b93abe58bddda38b0cee3acd2231e812e54af30a5aae62857db19e708910a75e4688eb32c69031fccad204fe015e70d132c26efde2091c3ca90ce3f444cd861a48b}
\pessHexLine{46618449ebd2588760acc2b72aa22221de1dd5c1f66e5ad5556f80a7230e8f6f9e651405369e08b5d433c7baf85285628a003118748478f298bf180826376c8cba841c8a81a4f2019f83751b55dd4bd400495d0fe36221cc13110192b9606fb564bf6fd44410cc6038e8c2952a245988644009e5625ad0d3912d89f095c60e9629ce35871b88e0cc3a93a7299e8887abe58bfbb9ec7b8b6751a5889589859780}
\pessHexLine{f8c255f9912c00282f299c661edcd6696233012af1657b0f16ae5477f3feef4cbd77a86d4566dff588a81348df9667527ac5c8d868e2a1b9f3b2dcfffb033b6ab3c1896782d6b22f2a8142e51e3aa8f0894178e3b798660ea030426f227f60d419ea27a82f705dd01c9215b4a0d1466ea362a2a2dc294b7867fc6d51433e5464e3675648bccdb5eb3f6491d5b34761d41ee8f42595700cb7294d2736c3964257}
\pessHexLine{e96e7535ab4d57552a7b60edc3725ed37d6ecb002297f1bcd5fcab58b8c57ecf268475dc45e933b22003bfc850baa69a2456382fc34aba9411801c94494276dfa11cfa111bb6ba8e1935848694610357e971c1c87589baa7b1e384c04702f4413433fc1153b68c0cc679593d51a75f976b6939726a9948730c0816c69fc9699bee7a76cf85149c9a95e456ba39fa0f73475ebd180a4b4c64f57507049a54974a}
\pessHexLine{e1bd5557960d76e62f961dbe4119a9715c20b851323a8241127a5896d6edd6fe8cd2dc4589cc41096519c26a600e02ea4f84573e4c71cd147b70f8f38e3ca70c42423814e118aec0f7b4e64f60c91a2223cec7f355aefc10ff1770044aa1f062aa4efa90cb111726560a57a59d12f35c8be86186b3a306c07cc270d2623d02c9775f901c5636c1c6a489636f31b305ca02f73ffce400a381c16d2e7813505ac4}
\pessHexLine{93f54c26a559f19bc79fb8af4450556c2ad01548711ae95ff52c9da2168d3e7c434bebb0b560bc4e02c1cccb82863f07b50b05d6e401fb46c0760fd4057e70bad14878f2e0f08d1fd4ec450323f71cc40d9a58f7bc16dafcbc8466ffe50b9687ab810e557d11b62897524b9c92f076b6fd1c75605ce7800f74f36a4f871de0f57ee5f495cbbfaf76ded0fd415df245b55e3754a932d0e135aef0206eb858aa93}
\pessHexLine{ea26e746e0f54854d47cd5f1cc8c599f901b39759a1523350a525202bc99f6651cc4033d5add864de3d42da498b33889cec7f301183375c059e37cd15362c59e628f3f8b0eba8bf2e1698804ee49208fd74ddb6b7b9f8d198f79abf0d91331a975dcd0e6a4d2e6848b1109ce5ed17340cf1eb0c18ef662c5599074148659995297a4ee72cff5e41807bbd6383293ba5461c90d3d10d35db16a5eaf6ab275b3bc}
\pessHexLine{c8efd7a7b153744d6b7cd43db1e97c4f6cbe017647df6cba41830ccbfbba7015e1a49d957c61a42fbcf38fd826f3e61bf72f559e9586828adba42f9125f2aa3907896c7e58bd848cf59c2df76402a03bb774fdaa23ee0a1debb935ae897b161abe97c1f8997bdd40968703954921539595a80745c66f05b2818860619d1272286824915719359575deeac3cb22f84dff8a7d2c2fe136b6437c51425c2d9385de}
\pessHexLine{2fe207b74455f2cb19c435bf195975e9725eb629185fef6149488626345a0303ca366bbcbb913197a227c7d83c90f11ad8476e74f3fecf4207c81c109cb1da3610917df48385c94e73bab394a0d324e850379f143ef3ec3364bf63b2e683a29ab5bcbfbf55775fb15be7975b9ec7afbbba591ae2baadf80dd5cb0c44f675191ee03136be68d8c5afefb7e12e46c39501262b8eed241b76b6f7fced47bb4b5b5f}
\pessHexLine{ebbaceacf75eff21c7e3f8243377c9ca771ad59ea05e74575ab354a7f354335334b875a9fc7ef783d8df3ae5d2dbb5059946767777b7bcd3ed47fe963785827ed7a16f50d4c7bffe98485d49ebb213d082ce0afa47fb75e1b6dde12ee43ffd59255f8bffb1934d796daae9391ffaf4b6fc3d3bbb526ecb2c636e9079dbaa1b8ab36ae2aaecf6a9ba0b794f5d9c3f16b88c0ce5ec3ab2204fcd688f18d191f332}
\pessHexLine{0c7b0904c2a78867b0e15ea5a4e91e0faf2a9bbbd403cacf1dee4748877b3a84ed36a8a32ea271eff1db05fc025148da44112365da0f24ef7d11fbc16f7bf8b1379e7fff4bc8f118b0c7db5c43b7b66a34ec694f5c97684ffab0797d41920a612fc867697b2be48615e07f00e8312ebb50fd3d649fa9ffff2179a72938ecba2e5f2fabf955aadeb8f27bb19856af0d662db99bf77fa022b82cb3aee989908fc6}
\pessHexLine{151bb39ecdbad64d93cf74a938b61cd42f0956095335f1a666359359e37d9528d35bc56c39da5a754fb4fce66ad1afb68aad78a11a7530e6d9fc11cfc578ecf287bfbc26d1b2ce8a558ff6fdf997a0b89e3ce02531bdcca7dab0bad23a9b816e3a47375fb7e7d5f94074d0ace8f1d28abe5c7d0dedddaae94b55d7b88ccf2ece32e807a1bb31df09986ec96e9307b1a9d22eaae1905fddfa81e82f1b0c6f0fda}
\pessHexLine{64ccf64c161aa66ce0756d4b84b7f639ac745df6cd32266b7bab886ee6622c9766ab6e596cb8f7d37961ca1097239b8d439984ce1e3db60421ef5e25071038ccbb8d5f960863b9a2723fb2d57e64dbe3dabe0c9bcfc6c24bdc618d05fdf52e87c49f110809fc18674c870f126d7d9c6eaf9fae1bdbfcbf9eee7fb04e7db4ce0687dbe8386bf2c7f6bac90f3f4aa73e4ae78ea3b4541ad1efb2ff0df85f504b03}
\pessHexLine{0414000000080000002100944cc353e40700001f1f000028000000416e616c797369732f515241434d507265706172656454617065645265636f766572792e6c65616ed559cd6edc4612bef3296a4f21b1f42412908bb00a3070224780633b92170e62288326d924dbc369524d72347236400ec122b90658ec31971cb2cfb16fa2274955ff90f3c391662c7937b16169baa7aabafeebebb69855a56a602c5971}
\pessHexLine{5d8b7af4e5d9f8f1172f14af98e2c94b56f1e429bbf2c4ad544ab0e2ab5279de878ffe02cf5823e61c6256212fd49ca93887b8ac04af434885aa9b4757a54ae0abe767c064028acfb9aaf92aa5574a68720e695b14b89573c56583a47189c4d750572ce62378f4a127d98ceb15bcf8ecfc7c552fcf2b2b2ee1cb96c9a69d8d6755215211a37a28fc95904979f5582bf9392be6bc5ed97ac9a202b73ee5b2e6e3}
\pessHexLine{222b9568f21979c3883cd7ba7eb6e071aba5bdc06f94e17f29e2296feaee549915fcb150712b1acf93a58ccb59d536241e2d8e89dbf36ade4cca4a4b9ab1c5e728bc89384321071f7f447f3c6fced0c7c4f3ed251cc1cd0ffffa0e5e3fe35f7355c2e545ffad5ff014dd24b2bc41b2a7a26e8836003f292051d018dec0f35814a1dfe1cc3a749c248ad7351c1d0319e996fee5d1f165004b42ad1ccf4b780a52}
\pessHexLine{479a18fe8e9683af989ce209b471461fb7b2a34235e7496d89c13fd7ab75c280288f3cc03fa835dcfcf367386f5883f4c4656270db21fb32e049ff808fc2391c7f0273bd98fef5c02cd74cd5961a13d0cc8a2589a9952f989a7235207b85435b04e05ba13a613e1569da6215ac6cbe1249830aaf4769bb0501aa330f30be583ba5e2b335bd2771a9b0869af7132a6d963fb539067e4e1fa7373ffd6a2a1b0b6b}
\pessHexLine{2f538cb839cad827862e61d60276474400830c7d1889050fcd78bd0323d64c748d6762f5b7ba9e7137e3922b5688b74266487285dd43e7d35b2a584c2795167a5db7718ce422c74dad76c1b1c992c89d1da5d9caa86142c2cd2fbfe52ccca39b5ffe43323652699288197634d4b186b166cc19b6ea7cfa0145ea6f87df6c269f56a6c0f6944eec4fa2873cd2ec35ce052865710daf571d1e0e3933443b7d1c0f}
\pessHexLine{a382932432de880b2eb4b4b894998203fdb9956959244331d9204d5bc9170d2cf4425d75aa2cd75597f913fc9b33d49facb6c7e64c66985f22451f2c4687a383d19c15347e24d465ab627ec6d382985b29d252cdcef526f8783030dd2cc05f8c0e42cd1b32cc41fa7408bcc0829ec32280635bf2434798796912db1e84011aa9ee23c660e7a33a1fdc29d579e4a21b067ad8bbbc3bcf75b59b690c912bea23b2}
\pessHexLine{c4f77162a680e9f8df7f837f828967c9a8e11ab79feb91bc4fb96b61af08184484231ec1b8aa30af0804f00543e7d7147c684acc371a9d6406e28b86b087c511ba06b8060825f229afff92c4e010cf0402189cb1f51458dde38aba4261ac2955ad3105cdb666d9191ae0c0b7abcef80e33063ff5e6db8e55567bb6acbde7d4706b5c0fdd367617aca8eb95f71242fd81b273615a185abf92ac3ec33c3d69a549}
\pessHexLine{bfb64ae828cc60cc59016c7418502aa32694d53aaff53738c1ca996896300eb657af52624eec6eb86dc66822a40193bbc7aaa5f1f0bf0998530e15710e798ac4a7765b6b52562e2a8334fe405efad1d171341824a165060e6f0cf00e32691dbaa9d6a0ff090d2db5599a52a633eeeb399b2cfb6587e7e6141d67b3cbc091bb0e7463156077dbf7c9da63a2779eb01eeb3cc5d647e4a60eeb674cb0afa51b9b22}
\pessHexLine{e1b3d09c4213cb8ec64d695e37cb742afda13cb556dfe83933ad6856e53c74a5d15ba9fdf6daac373cc22fb5a77076adf70472cdc45e29fb6e308653f2c375c5b113a490e1e25457f1d8fcb4059a53b7f8f17b10e196eacb48751420c82251bb3bd6e9ed354b71d0b708bc38937e0a1598079bfb85d9ba42cfe1269e025701116e224c3cbac3945214446e8624f14f9611664c584fe07044357b98d957f54a82}
\pessHexLine{0ea97f018c38d749c96ea3f4848e08bbb5d2eb8b0e8810e62353e64198d3af6d31436075c554f2f0314b75ccb27bc66c5b6cb605f74f1d330c1461758a1521b197f912e0eade6e040128f9a6cd186d4706aad56cc6edbdc33de8d471ce93b6e0f4a4c38ac220b63ac4df4c2b9ba065dd23104b1bbc3fe38cbea69b1349a4079e0e95f5978cae436d6254071aa28b7defae7f18446567acb9a51feb966c21f473}
\pessHexLine{95a0836ebb0d12a3e67aa76bb73bb995cf2577e37a153b51aaee0743bce5e70e1a463bddad9d2e34ccdea332bbbc0f3855522ce7a59bb57df7344d60817a997bd1435e8b5cf5d3096f7493e04cdf87b74e66ad776435c7794ba3f710de6810ea9b9217f24cc3048b856ddf727ef6b595fe2db4856b7bba19da5ca116bfedf1a98b0eb5f7b268757f78fd0c6f72b3aab9dec721a6493d60cde7059226c5cd4fbf}
\pessHexLine{12cda8e0326b727abd52b4af705fb3755fac0d8dd3de1e7fb03bdd59ef2652fdc4f8ff16fec9527aef5ca996f7c92aef2e85e5a07d9a6dbb159d18b1165a2f0fc164790a864f2ed6df7fd61f3def7aca734f53f446029320b47878dd19ef2acfe86746be3ff43cd6419fdb0563c2626e4e032ceab9735f966e73df1313d17773dffd0cde74e07dc2f1e0ee3bd07ea0bc650f355ae0c44a7cfb60129f5889a52e}
\pessHexLine{7f943ad495dd743210da9dad51a9e61b68daccf66bd7702cfe1a66556850976bd1d65c73427a3dcce81aba923114e91b0f0d3ae5b6680add14b234302a763d24daa69853a8b7b2576cfdde713fc5a8dcd2ac578c7c1b339908bab662fb7d3f2021e82cba374ab81de8f4a6746f322bd9b0340d87252ccfff15617d67b24f182e56168db810fa5bf6117804fa41666e1f15301b3649425477691d622ed32587cb}
\pessHexLine{84fe0dfd17f2ef504b0304140000000800000021008046a46435090000bd2000002c000000416e616c797369732f515241434d507265706172656454617065645265636f766572794d6173732e6c65616eed59cd6ee3c811beeb292a3712e0c8b1815c9cd502b6b3c60e90cccc5a4ec6c840105a64536c8922e9eea62cefec0201122c766e418020b96d0e39244f907bf2267e92547537ff2cca23db9b4510c4}
\pessHexLine{f363fe745757557ff5555553ac8a5c6a38c9587aab841a7e717172f68b3792174cf2e892153cbae061bee6f276303878f12338cd65062ba614080585e48acb358f20cf40271ce2324de9a9990dd2cd0455b0900770237492977a80b3b414a116d9dccc1299d082a5800f591a80e2a1ce25d0df347a71934b9234174a73a986f0e26090b1153722e1cd67e37157e5c1202f78065f942cd3e5ea6455a4221621d3}
\pessHexLine{02357c2bb228bf3963055af5394bd75c751e5db2598a8f7ec633c54fd2792e51dd15b9c08a1c7326c3e4b30d0f4b23cdde5f7094c037f006c7492bed52844bae55ad43364ff99990612974e7d9db5c2e8d1956be0af15704a762fe1a453174811a0cb23c0bf355516ad2cd7806971e0c14d7d3bc306aacd8e673d444cf38c3350f7ff263fa190c0a29d64c73f26f2ef9ca6cd9543a65df9fc0291cc3e56dc1bf}
\pessHexLine{8677e722d378052793e6fa74021ec7212770f7e1b770ea83b7c6bbb1269178773c00fc3130c01777dffe19b80f23fb00078e800f55b99a92eae0c5650633187d0a67789bf2cd30cbe56a7c4d3367be3f18ac19ee3b99f7fe1ad7b8fbdd1f51a757fcd75ce6703d69de7a298f3548314f340efb39e281c6a266510a91046de7fa04d3177089b05a71a64ac2a1323bf5426936e7408bb3547c6921c15295438238}
\pessHexLine{531023e0989c092d19823dcc132e79a66125361aa528c863d06e675916216871571c562d2c2b57172c8a6cec8c69c5a9f1cabb5779c65785be058fde9c4411ca44ef5d1f8fae7d6899e6acf127c6c59e64d992b60ae75cd0e5ee09e029ced10e3b18bcb1b9bb3fd0c791567292e2d028bdfbf0571a334c7936d7094a49243d97f8dc4c6b5e2c9d87db5830c6d8487840b52e60eef9a7670218abad394b5877a1}
\pessHexLine{35bb45596516e3a699a778276f6ae41adc15328fa606c75e7c3c22fcb13efc3d5a1160be1f184b9eb09a994dbb8a6493de92048c621726d95c828c537c897211f7094c7f48b3bc2440dd9e639a93b0a7790b635ec2d61c304e3d467032183a659883f68d1044d5c8687c3fe0c25c62ead11f351c2300c1ee5186798529050efdee8d316b8186e12a4aac8a296d48c2c9c8d9ed34640a5921a1a8587eb218ae19}
\pessHexLine{d9f7cf7f9891980fd107ef926520349f6a59721bce61c232dc111b0798d00a04b288c98b7929319f792b26976f31ef5845bdcae36632c6aca6847c96f070d9679cb56bb73d769386428df315f7fd4a68bdadb5bd7e1d717d2fcd3c7205191028a3f9058f5374b9e5ba29fee9d8651e0745821e3b4f45616e272d6fa1a326839a3f33a4e635afb753fd8f10a89dd490a8450e8eb2e9096b90bd816f453d8f85ef}
\pessHexLine{7bf949344c28d8daaebdc36f495b14a6a8375e1b72884a53e0e04baa15f1d157f025d501883fcb1f5f812ac310df8ba40a0bd2e11e0320d6fa72f0c30a19360844d28bc45f6261f77f1cfe6771483e7e120a6d22a1db7eead863df0d1cad398f56e8f9716013ef3db43d767a2befd37ca784c8b003537c3f1ff8c323584f806948b68c7aa44e847abe61383619aadbd5aae948d86c26f91a2ea9d91b17288d5a}
\pessHexLine{1d788fdd8fe0aa6a003c81575843807d8c309d55803549df7bbfe80c80830358dc7df88bf81aeebef903d8166c6c7a44af6a60f7a928fef527784b0de7acd137e23136b0a9d046e35ad1d94e552dba3bbdf3383191bc6b61a86562b7e5d2f23ea144eadef3e3eeb102c5df5053830be8fc1cf3fa8642c6f336c3c3e16140ff1f81f00393f21744b9f691296df0f5918977c4d3d6d4668688290e613112d47866}
\pessHexLine{4e024f11802860780877dffd6d112477dffd1dab4d7a7244324959026a1dd0883d5b28e270fccb02d778e1bc00237a89bfcda8aa823c868e0af5f255bf26ac0ad5ed8238a4ba69d60440217ca361e16e9b22cfd9f4c94f3fad0a16cbea16e1a6c03d9173ab45495a781e0b4adf288ba84ac8e766371e36334c721172b23247fd65c756573a9260cfb9595476da79d6483393248acacfed3a8fa26677e8b47690}
\pessHexLine{36fd41f1161666096b268caa85bcca12bf65475336465413f3eba9c5689cbad2d874094783ad7db00e5f0cb11729b8d4b793edc30ddd8e35131096f83f1aab9638f3e29119cc70cca3529e4b2deeec8147a4d0b7bf0115b82c882a287f64aed57683fd681eb99763b7fdd34f10a8c5da69d1a034e51a38ddb548d069e0cd8e47b37eb271f9e3ee9bdf778f9eb8c906c18ee768f9f1686d4aa66e87df6aaa907e}
\pessHexLine{4c9138a4d3a5a9e936277b35cb9bbed6f531ae01cf69b9d9b359deec6896fbc434dd32b9a1eeb63513e9f7a6370626c9f39fb16eafb03ddb7e2373abf3df2fe28e1db93ccf6ee4fddc9d486e5c535b0dd954d6a0f10d413b146eafdaca3f947eee2f6493292ec7f0b711e7788c074d184d6a4a4cda1c78d8e6c0cd16395a47bf41b00d718079847db4f5b3b9dc3f8bb595098c0eedc30bded4702de2ea9c086c}
\pessHexLine{41619b9b5d05494b5ce5d2f1f2d5f6e9f3d5649baeab63e099eba14296452242e954275e19166ee531ba7d6d0fc5bd53a17fc54343846d32bd6a0abcfe36c4a909ad95fa1931361ad4d2cce2ed7b1c5ba38ccaa4800e624832563de843219536233d3ac81ee6f179d6310f67a0378758a789ccaf23c6140f5013e0cb6c9da725e94deab416acd11657cb2204b2901bc4393eef3ac31cf3779fa0404cf3711007}
\pessHexLine{b4aef9cfd622adbea0da55d7173480e9723bac777c90a0e04a090e2f7b01e109551df5bfc48d249fbf6ce5deabf675d50cbbcc2a605de5d6986eaa4dece0e10aad7483841a5a655c0d27c88f34b3f47b10d09c54a086739e7149d141dfb3d6cdc9456619b43ab8c018a64a943e7ed9d30be348b3fd6665224c1588840271b7b7e47f93b7247ae823ce79a237a4f54662cf63e88bce397d5ab447140718f0b707}
\pessHexLine{d8449ace5672e41e14c6f07dfd7532402dc2b48c684b9021dc679a81e97fcc374755228d0a4ed44e1f9788e049522951529663c9cbb13d8880c2a7f371a76988eb7cb0752eb47fc359f15a87f7fc16effd206741df73b5d9e3a2077b5e6b613fcdda53b391d91fe7ced732e20ff4b96ea299d53ad1da7f4f2ab68d9f7ba0e4bd62e468a4c118cb9e5aaeecca6d4e169f2ad5d5283d6ec797519dd11d73b79884}
\pessHexLine{cee90ddd19b2dbd544f5965753907ed093da831a078edb9fb5468c0132e05944fffabef5ff1b504b0304140000000800000021005cd3fcaad30800004f2900002f000000416e616c797369732f515241434d507265706172656454617065645265636f76657279556e69746172792e6c65616eed5a5f6fdb46127fd7a7987b2a89286a6de05ed4ba809b8b9100cd3fdbb918350c6145adc4ad282ebdbb94a5a6}
\pessHexLine{050e4511e0de8a030e7d3ff43bf4bdf74dfc496e66772991126953891ba4c1050820727766e7ffce6f4c31cba4327098b264a985eebd383e7cf0e4b9e219537c74ca323e3ae6919c73b57cc2b4ee743ebdff1778990ac3d412146789f88e1921539063303187149fe61c0c1142cc92316e72e4809b981a0aa390b413c9982b9e1ad03c3252e92e182558023a6311d7c0d21148252602c5ba7f25d508d94c8436}
\pessHexLine{5ce91edcffb493b219b75be1f9c39393aad09d8ecc780a2f72969a7c7638cb1231169193d2bf745b2baf5e1c9dae48d249c21f0815e5c254debd926a6a4f7527bc12e9485e3d6019eafa88257394bbfcea940d137cf5379e6a7e984c501d13cfc8a270c2998ae2870b1ee55604f77ccc91982fe0396e518ed1a988a6dca0d55399467296e586785a9b215da7a3b919c8ccf298b1c5236463869c190d7b7ffd8c}
\pessHexLine{fe753a99127366388cf818d07cd9d722c55df0fa0cfa70baccf80f707e245283bfe0ec02022d738546edc38921aab310820c9fcee0facdbfe02b299370bd46efae7ffce5fcfaa71f2f56efaec8ad1d00238ff214fa07f650f06c335c98b16cc046a34f208739ad0f97f8123054306a62649ec54cf3a34464904190df9b8770507997c3bdca739909c0384ff9c2c0c23f46b84f03e993c102bef8fc4bd06296c1}
\pessHexLine{f98a41975ff8ad4aa413fbd3ee9069b2847392bd1b779df4c77c9ca0dd07fcb24bf19c383d0618a4b1714c2a87139b4e8931e9ad6779f209442d148fe0fa1fff01abbcfb79f72aefa027c9dd52d1ce9c611e5390bebe4419ae7ffa3746d853fe0d57122e2fd6ab41c2c7062c4fdcf635a636edc5701b253052601c6d580de00c0dee8a1286db84fb583e7f2a533ecbcc12025a3a1c8d14d71a82cbfec16508a5}
\pessHexLine{733cebd0291128964e290b90e6987e3613605e703ed27e330427f6697363883b1de738c1ada3e4fa9fbfd29e5ec2d38989914bace8bdc2f7966cbd30f5ea42df3270c964b571a5e126d9b6b3b025e156aa6e98b78608accd9c31a6cdc9bc151f3ece9e8b1ea50c56c764d9dd386d1049855785b9ed5440e3a21d03ba149ee22d007b61e5c13977b81cb844a0cc9a7eb1e8edf7f67a7396d8c5df7f2b0b157785}
\pessHexLine{e103a3f2552948b8c1e44175664c4d5f61d5760204a8163038f812027bbd3d887934ad13d749da2821048bde5e9785614fe81339e3a13f962f18aa1fc974a2c8214150aad7792ac652cd4e7c1d0d7bdef225a172c7d7aa4adc4b4bf38da510e8e77ec518e7f1c50d55aac9a3c798f38fe4ac270aafa28b6db5f8bf8fefc6c7644cf4c5eebebca970ea8fa672ba7a89a5d33628c17b299c24eaf7f01939c3d9f1}
\pessHexLine{09cb3001ecdbe9bd3d1b3cf537d5cd61ef827e1af6a8d373e668f05b0dd1dadfd8854bc5670d3ec76bfda3ba3083f9aa216de93d1f330da66de5224cc2addb52df5ad4d6f5147bfbdc76f0f8f60a6b8f0d9defa845c2d851e3c43eeb3c8a705dc4f872b3ecd60bdf5d87238590afc122de2cc3daf9930e4238771f4e11b7cd38d33982276c3411064684c4a2988f726ad5861ceb12c7aa952db1dc6319a24217}
\pessHexLine{129e13083510c409ec23448ae8c4c1b7ae55cac2414de57042de211a8d9a2390c3ae5273847723ae8069cb44a4f6a5c57654b01c8c5c4b5c20ce8f2a7463fa39c51dda062da2c6b65a15415c98a565c5eb1f20951c13904704acb99aa33f1f5ee6620eaf2dbf552bb869ff16bd2085f57c8bfc25c2d856c4b467801c2ad806912926455e40b42b38df14ac7d4b31ed7a36b021de0e2c2e2ad778a93c131f2f90}
\pessHexLine{0fe5b6c57ecfab6777ee64801d65af537f671bfe0106d8f7eaadb0448dfe30f7cfa51a78279170fde6e7e67bb295028d16d9fd5a5977f585c2eb767cdb28519d51b6faf18fd54abe2f2613fc00c19696332c712deff2989aa74ab75c4c2c4f6922590cccf0f613580787c5502310f8eb08ef33b7e06f0399edd88ebc7d17ba3d2b584d6a4f627b7535d142a14be574efa177e3b7355330653ed6a0750c04c8ac}
\pessHexLine{e538611341c9acc81aaf400511070c5112eeb3dd562fcf46a41ce227ac3a02586f3f242015865ba4f3d6a40eea59446697c2b628ba41913ac0f7d6a254c2da0ed8cfa4ba7904bc15e8c5f46ee85ba988a5234112e8d560789d06f6f1999b48075f09f3771e6158ac87c6c119fcf717784503fd616dec57d6b7a2c9e7b95704d6a2d4064fcd6de1298b2a78f1b96fb76b3c763b7577b3da7a7615ab53272eb5a3}
\pessHexLine{3d92ea8aa16a68fac72be30763fcf9d81aee86c17a91ee76527aeb6e0b20ce2f6a21aae8f785b620b54eb43108ed102809266a70650dd580cf31afdf462b1752421733e0c71544b7d2ba49520bc484ee8d6582a5c4e64c8e2981cae12ae4612de642b2094fb9a2bf5d119e99af31582a923204c3e44468420416859523a246a27af8456a39f906c40ee1d84573801c7b6cf481040805808f853a296dacdc1c20}
\pessHexLine{7eeb7b0d90b278e500512e40302e6e0f90778c082fc22d11a11a2262ddcdac6eceed815db1d21a0257eb7a58aaebef6748f761352a160ad310d84d065ca3e26df9cc4e261ab978424b5542eeed1de219bcac03da05a26fd7bb064f199979a0f8388141c158e5e9b394137717efe53ed506734d7f1b0cfb07c3b0be377bd933d26db3b382d513c6b53f3147f477c7471613a1db8e1e63de5aff55bb1b9bea0b94}
\pessHexLine{e3117d8370495d45b0d1a6b83fae9fd8af0876f05e58cce3e8846f9d72cc6299c6f6d67a6ee87d87cd19f569fbf0aded3b6b2b6b61cfc0d50a911eb374c20ba851d4e48074af2bd0c515e903a1814b4de96eac3c1b63e33f51f1d91c10ef5e2b8a02d65c966fa0ae242c5e469dcd11cc8a570b2eebcbaa760eb22156fdedd3743b779bfa3af26065544c1b31f356dffa54bff289620a32ed84a3117022276e9e}
\pessHexLine{6c7d807d354b3b0efbe4aed675110a198e9d3cf66246aebf11f29f0675b139d753fb4590fb44c84e9a75cda878a57fcdb4f8cf745d56c7ba6f7bb9ed38e7dd210e1b87bdbbf228cf7c6bb8d0924c721b642d536c7b947a877c779d505ebff9f9c682daf2ec8dd9d93b97a13f62ccf841abda342b5c0744d3b8b09667a783c58afed77d7bf83f504b0304140000000800000021003dcbc64105090000de230000}
\pessHexLine{26000000416e616c797369732f515241434d507265706172656454617065645365617263682e6c65616eed5a5b6fdbc8157ee7af387dd925b7326307ed8b1b2fe0f5dad802b978a37413d430b46372244e4391f4f022a9d93eb528baaf058a3eee4b81b6bfa0efed3ff12fe97766488aa22447769a747b5110849c39b739f7398c9a66a92ee83811f12257b9ffe5f3e39327e75a6642cbf085c864f844e8d752}
\pessHexLine{3bce83bd1fd063352ea888240569126859482a0042530342456af632118632a45c0a1d44a49250ce4924217022a9655238aa905a142a4da850c16b59f8b4f7c049c454e69908249d9f0e87ab72384e9ac984be2c455294d3e36916abb10a2c89976090ce4e440651cf5595162b2b2fc4552cf395a52f445cc9dc52ecae9fa415c49a803f8ea4edce572256a128709acf6592cbe378926a554453560c0dcd014f}
\pessHexLine{e732288d24f6fdb93427769c042a4aa75959b008d046c0408e93cb62946606612ae65f00a7b892a2c8e9e0c7fbfc739c4a686570de5cd321ddfce60fbfa28ba7f2e752a7747db9dc756309636835890a803d5679c1b01eb9614c218c61713dc7c9b4aa70060ae598186728630843ae02c49982118033c7736bedcfd3a9c0ba7b7d7874ed51874d4dd9a34387f07b668fe142a363eb2535a6410130b00f8f003a}
\pessHexLine{15053c61ee3ff41fd20cfac3d237e4ab242641479f921a63efc03fa0231a8b389774f3bb3f1be88323c51e95509e4e7160067a38101e4906827e654348d3880999a595f31ab9dfff816b68bdc3899782b6b2f79550e8f22e3a4064eed1cff0c6c197238c284168541c9b93095c7796ead0080146756ca69a5240eb99029a4a44c0f00ef6b4cc7392705c8612397dcd1cbef6e9054863afa0746cd914ac619553}
\pessHexLine{20b456802d229d9693c884322b9ef342b8d4d3b384debc62952f32097786150a3cd1ab4b727329c3bcb606b943f3d63781071b180bb8994e7fc1c63ca45774f3dbdfb726d9dd96307e05f4a139c12b6ff9682de77224f963953c17099241e1f9e33406ae3b2e132a49c156461264c042a771dc3de57924a0cfd6197034e378f684ca832f182a73b6777b92b9e75f216590dbf5d575b9816f550011b7f36e226f}
\pessHexLine{8df5c1adac3b696133672af1b77296a63d8964f09adecc9a0c75473322100ee9491a96b1d09f699104d16331f35fb2a71a2436ed67aaf84a063483c11024dbc02df91578cbe2ae11cec6afda7cefbe960b0b0778f362e1f106d9218faba5088f9155627e58270940a3925a9a065abf059a9300c7bde320cc522da7eb91340a525081a9be37116509456cd330bef9f64f0ce3c7329914119417b1f1428d7583d6}
\pessHexLine{6eb4cef3015ca21ff386e57a8edae0fc56998d922a3aaa8330e3783b8b55d60dacf5c8ea04cb56e2c6a13ccf57f910391e710667a4ab0518c5b2a05372cbaeecdd327678f4bf998b6ad59c755573b712f02f53e25b35f56e8a7a9b36ac32a04e39870ef11880624e118ed76a76d98170356f0a5824d022706d8332925005326fda48d72ac6eb39de610b5897c45330672ba22cce5b97e51fc04ad3ee52437922}
\pessHexLine{1334d7b1faa54a2600af05e21f8452317b821ec7ed12740505707fa1a2465efee9195dd8facc028c186ca0a2cb763fccd534a334891774717ab982b655fd6d3a1d993f911eec0c1a2f5918c6176d5218d4420591e922dc6d5dc52955568523a71194372cf2469adfd84650dcd78cadc46ef9f13d6347f2bda4b496ff9844934e0dd12d1ed25b3f03a28733dcc969c06b93dfc839da5792d7f7729edefbd29eb8}
\pessHexLine{12c28954b4d9b506671fc0b9062d8b5b92d37bf2de81bc7e270706fdca667973dfa990de39c05768f6caeff6fad8a32356b8f5a8f40ed91c158ab165764b640d9675fad271c4d5959695e99f8eeb3b113cd58413fde38f54afc97c431fd7c5b50301463537466ef280dd192fbc30e38fdcb7ff0ecdf4c3ed72dd1e864e2b6504d235fc495a2688fb59de1b08503d48f08c2cb3dccfcbe983eb1f1e78f409df78}
\pessHexLine{dc1fedefef7f329c8a381e0691444b25fd19814a0800324395e3000199fbb57211a42722a390f6d15e6e42f3ec4da123da331dc2c4b78ad6e8d590c0facdb7bf363a77d74e6801eacaed9e5e97aaf251edc2933499e86641cb316edb1ec167cfb1074a66ddf30b748b797fd9dea2f99a8b6c528ab89e5ba546ec926dcd0c90a0f2e60a9c9557b10a702b9ee038000a58b49c275d0e4fc79056710d071ec316b3}
\pessHexLine{949adbb5d0d3dca79f16d00e5e285495caa1d03d20eea1df17cc58837d25752e57eed32baa3ca49d1c85b5685cde68b2be25f8b8b587bb7a5aad66eeb75874e34256c3f0a25ae36b86ee4c80d6373bd3928e3586e5b435063be56d666d4b1b4bb4c5a2f5b2bd5c60afa672b5a8a3bf73fa411bd1cdd3a0ebf5c6c59b8dbe333659baabda114b7de9f5666f76f6c26ccf6d6766ae5990f1f5073426ec91173ce5}
\pessHexLine{aca7832b57e53a61dd764bbec7f5d0fa8f1a9ba6d48cc4fc031f376d7a44f73982998619b941d29ce5d1bc25d94ccdf0e768bf37371bb0aafd7c319dd2cd777fe90832886ebefbebea54b1375de3bc302921244fba3a136ff4183319c77b30af4a78ae969044dc2e9a399b9d6fdb69591bca4b3fa80bdf07f7016bf55dc704ab1ed3bd49bb3b394ded0077b86dbb1b436503b8519c91ce4ca79a91495fc36d53}
\pessHexLine{f0efd1f4c55338d2342b16bbe25dbe9b81becf8318cbe21e2e6410d74267ab4f186559b554e817374c6beabc1dca4085b256e1329378f4d14726ca5ff2e0dcd034986656bffb54c7261ed119ee98bcd39df17013db3fd760fbd06f745b671b981af77075225026a623df1853cd090176b5182d6707ef9ea641f1ef7f33870b552147f27a6480a2c1eaab75f59637bb7b3fa73ffac9a74b80492b1c2778deb2d5}
\pessHexLine{3c1f4c2ed7595a91963cebf7e525c059e6773b7c69123c1a0bf3d192bbb73251e314efdc7ad47abb4af9730accc11f31db6f9e4efdcdb3e90907f6b30b03a460ad129c863f04a6dad2b6d541cb4270f5d8502086c681fffbeb836178179c654f6a2a71c8d174bfe46063c50e23373414a685786abea735df771b27f03bfeb07b50509d4700cb2c6bf14d9a305c07bce3d579c2f62135cc7c5381331ef2fffaf6}
\pessHexLine{1f5fdfeed283f74aa14d12bb55c279fbfd629baf236f654dc61ba6a50ee472b8f71eea61671ed90d8beaf688a83a03e7b5f266f4b1a5b06e29a36b8574a518f6f464cb4c671c180db8bcf057fbc15b334523c065f3cd01f5fac03cd7155b6c1ffd365c57d71d9984fc77d3ff9bf927504b0304140000000800000021001002ca110c0b00002b27000026000000416e616c797369732f515241434d5072657061}
\pessHexLine{7265645469636b657450686173652e6c65616ee55a5f8fdbc6117fd7a798bca4a48f47ebd4d80e1c2bc5f91f1cc3491d9f511f7a908925b91259515c1d97944ed7c44f45d0bc15458b3ea60f05da7e82beb7dfe43e496776971445913a9d9b1429eac359e2727776feedfc66662f9ecd4596c371ca92958ca5fbe5abe3479fbfccf89c653c7ccde63c7cb2104991c722edf56e1f7e005fb03c5e70c8e360ca73}
\pessHexLine{08449a672281b1c8208f3848ceb2203accf8249639cf208cc7e342e262175ee3eb7c297acf58c8662c0b21612b9e4908580a5991429122b130a69d5892acc0e7012b2427b22b9a14f00496114f69a0378bc330e1308f18ce8825ee23999ff0d085c3dbbd94cdb89cb380c3cb2727279b22f57a628e34be2c589a17b3e3d93c89c771c068577813a7a1583e627394fa194b165cc28992e7c9050f940ae035edf2}
\pessHexLine{4664e14bb573f568e869e234709cc57934e3a8a6979998646c566e59896f9e35634c2b3815a884d9bcc8892e2a33d0c392e79e982b0666ece219f294fb9ce5128eeef4e95faf37cfe205cb39847c6c4cf34b9e89726b6b0953b80f57bff9a38d1fadecb9e5dc250ce063b83fec01b868c239582eda45e6d0b7e1c157b5517e5eb004fa30688cfb719e8a1c7eda18d644ac8771fe0b1eb8628c7e847b4dedc6b4}
\pessHexLine{844b0977e0a8312c7982ca80bbf0d17abf50a41cbcb5ece81722e3b36df93dbe404eeb4a38fb82d37b588ec02a70f0699ca2d857dffc1e347fb04445e11e00d6b636896b57912ce01e0cd5348078dc229c5b2439ed80e2e4e4baefdebdb37c2112ce52b202cec1977d180e51bb36f0045daa8fba077f85542386e72cf2c1f291c387b88a8cd758eedbee84e72fa4ff98c880af17e37191e8bc3e3cf8e45390f1}
\pessHexLine{6c0e67b5658e16de9d0b890ac08df48c2d411d287d838475e0e773fd0595e5ca54044ee48ff6d1fe3861934eed33e2590d6b75470c1fd983c15bb48015d13bbf7ca0f553fd606cb3d3381f9c35ccc19cc6803f827b1bfa33a6b4421ec421076bfac0b7e1c30fa17c6657dffe990c555a285bb6a84d79dba8b21f27a33539d1164783559487fd3559802062e984b7af6b8cf5eda1a7d6f00b8627e4154ba7af78}
\pessHexLine{20163c5ba938654c98b2dce3e7e0e10faad8421f41f363b05dc4f9caae984d5a982dbdb8a9bc3afb4a516bf6b5439905b8d8c125ee4c84c88127c61e528ba62d637ea5b504bd3ee8f6fa60d3eb830daf0ff6f47a2d311e37e83f581285fa84deda063b0ef6b64ae8942b15b49cf47627288ffda6489ef1ae2871224edcfa2b4f8b17a953e0e3d03fffa1a51429a2e559e468637879567027cecd17b3a9a1ed61}
\pessHexLine{6476a2be437a75e9bdc7d2d0497c27e5688792024e1ad5e89f4578cc172c8b1528fdfa149e230baf5773fe359c612cc8f11b9c8ed6df9f8f28533854803f2910ea78089774de2bb446844d621ccd0530027e5cc8b3ac98e7383667212d283388de328a13155dca940339c6df15081cc30483e50c27cf1846f040e0084f739073040b968b4caa7ca0018a8a8bae78b4c0c1939c029af51cfef52778892950a613}
\pessHexLine{83d78a8474f5e7894a304eed3218dd6891c6d704a579449eb7ce2acc6965153c7701102d1713cc5c122dcf23b0ee3957dffdadbfe1e757dffdddc4d53166581730fc14acadb868e9944ea73aaff838d16987eb334c089f9c17f1024ee1c21db803dba5f86fa264830a4d38a2f723c7ea3b17362a66d1ebb5a002b1eb0522cb08d0dbcd60a0e014df0cde76b2176302746a5f7dfb17830f5ac5b84627a198c7c1}
\pessHexLine{e9faed1a3d34f5f73674d3934882051e59e5dd4f93785e53f63a3e56ead90014a5550415d4585f69ac0aa2453a1649d8dccc4485bae52b557aeac7ecbdc23881fb63d235c98eb3891ebea4a14b6548886c3de6d158364e6c52ba9a0e03fc86aff8450e17559c24c63aa09d1470431f5a7b8b01f21b2c8fe58b1c63174ba5878121c2c364696a8d17da7a28e9b412e282a0e4869c628cc6c4f00f7a68a80c5543}
\pessHexLine{3ab2c6d537bfdb8728729efe8ac6171c73670f0ba3f2245dbbd8a3f039aaa1fc67e3b12b57b31925ae2e1a8aa899448e193cc01a63ca33674768f1aa6c0e3fd5160606a28b1160d1964e20ead5826759b9c8ff629484f228f53ad534d7951d5a4d393423875e904f1c39ca2f1c86bb2beb69587a81d89851f25eaf37a12acb96822494459689025fa312a8cc4875d56be0acb78633173e4b59502f89593693da}
\pessHexLine{dfb4adf0a0a7396659c034bf252269925ae2c7aa4cfe7e51891066cb706dc1cb6ace5ad8f63a72b7b0f9bf19bd2d3afdfb3a9edaa5cd423ada5fd4cbbe5a70d7559e14451670232ca5376391cd4ed4e0b53eaab341daa15e64b470e274412a7188ca2f151a4d5bd2c77af86da69155ead8700b6dd75a51a325b96f7a240f295ae12144c91a4878b9afdef531d7ffd6c879d98a9c979bc859ad6b71e6a69e87bb}
\pessHexLine{c3ae3adba79d38b14fb8a9234485a5cc3c923d776c5dda7164a6af2da72a638340eb12a752b67359ba42d3724ee4446c54e1952e284a285198ff1425e91238abbe562eb65b761d6bdb1d6bcc12f97feb597b21d50ecf691a7ccbcc751b3bbb99286d79ddb4385df04c76784c97cb989047390f957aab920a781512af2b440ae201626d4e95e13813335dec2d05f0599c5349d8c0662a00690a754ab1360c7bba}
\pessHexLine{65ca6f2bcddc2e4c0b95abe955675a2beb10171f628599519b91e651eb5564bb40f9c902f11ba1f3d454bdf646d5db81d86a4463f0006e9567ab14c40de22c28e21cae4147ea64e1e68f84ccdd801470a0ccb0d9847ec535de4857335ff2fb1e45a5dd5d44eeca07f48e9e4f09d34df5d405b4468a5305679807c0e0d64e5dc1010cee0cfafdfe2d6b797064bf1d1cdc693452370bed6ecd9572bc8ffe7472d2}
\pessHexLine{5d886b4e24c5b8f721afbae172789744c19aadec11c91160091e75e70a5a30a7dd093de5632a08634d192811bc3d556e7da434fe316abcd4fb2deb2e7e1edc51918c7a7c78dab01ef3f4c718f904cfec31c45fddb9cb30cfaef798ceb5ab7c5db9caf9c85cadd4ae689406253ce6a9e4c7c94428fdd195d53ab848365bf7a04c0e5f5d49412a96181e92442ca50a1118dce84a23e3398b538c2b114bc687fa2a}
\pessHexLine{46b7ae84ba7c02dc691253d1607a55aa506b8610e40313546a202aa9714944d9ed8b58e6fa1458610221c6a68df63756af744c68357572c13abf3f3cb7a146c2acc2f592f3509ac9609da8a7e6441b676acad757168a6565ea1ddb9ac2a22b35b6b44a88d4e7aa006da1014a48cd3d26d3dbb1a554ddbacef811ab70ff6a4729f8d860cf0e0d9baac7106ea98bf624b457f5b4afd1eb71ba72edddb6ad1a6395}
\pessHexLine{4becb36a5a6b82d5ba50b5c85612727695a6ad559049a036f971f6ce7b47b5b4455f48729d93c0320ef308c664654e372ff55eb55442c73a74c820e26191f0d684e38da2d201a0b58ce2daa85c2ba16d371193010e1ef57a718abca401dfded44bb53b77ee6ddcddda66b76c6623e46120376dcbad699f8098f10943186ccf243417613cc3608eb274a65bda0ff76b2bb4f00a57bffdeb5683a16d5e557cf331}
\pessHexLine{420109475036174b8232fad0fe4bf768ba6eb0d5f76bc4b79d9f79a482463d5e6368d86f5cbca8279536a0776dce8507a4886d6323fc12ffa422f5aceed66c1709128b9a915a3a8f745d7448d538d58bfe6331ed1a96ef1bbbdbb053fe30d1dc78119d27baf2bf4924bcf102dce92be83b0b55eba987e9c1917ebc51342dafa65be2c59eb042e8bca5df7da158aeb1f887c3d70a5d0d62e1e9bc31e87dbf0827}
\pessHexLine{f700ab2d80933740384c670b15b9707489f9abf210d581d2d732ea59164180efe3a86c63089f32548a4a1173221f430a11dc1d4ff7535fad1333fd89c91adedbe588a924d7b7fbea7fa20a91bffe1b01dd1a6a2add692a74ddd7e8ca10776bdca36480d1dfd2a0540e295207474e5c9176356b36023c4f43fa6dfbcbb17f03504b0304140000000800000021004de6f00dfe0b00005c26000024000000416e61}
\pessHexLine{6c797369732f515241434d5072657061726564547269616c576f72642e6c65616ec55add6e1bc715bee7539c5e24d895d76b8b496fd4288022d94d80f827969114315862b93be40ebddc5dcd0e49498eaf5a04e85d51a0e8656e7ad13e41efdb37f193f43b33b37f24254b91d30681c99d3d73e6fccf770e251765a1341de5517651c92afce6c5d1f193e74a949112c9cba814c9a988549c0e060feeff8a5e88}
\pessHexLine{28a188ca14b4719465179488b848444269944defaf0b85d7794295c844ac49a782a652559aa23816a516c9202e52a1448e774a4619ada54e298fb45c0932bb17cb4ccb3213e7425521dd7f30c8a385a8ca2816f4fcd1e9695fbec1a028454edf2ca35c2f17478b329353c8a56591d377324f8af571544285e77255e8decacb689289aab7f46594ad44653976d78f8b9550d10ce7c31acabef936ca6412411f3a}
\pessHexLine{1179258eb259a1a0c9820d46d6608fce45bc3492d8e717023bc5795fe26c46475ffdf6a9d17f30c88b3c2e16e552b370b061ccdb07834ae871511a568be8fc4b70d31311e98af67ffd90ff1b0c56118cc97bde9cd101bdfbe35fdfd2aba7e27ba10a3a1b0d06a5922b08cbee2894585022675257e345919097d3ca6ef1f1f13c4ae04ba352688928276f451fd1f0f7b94f87bb09c0e0902617032268b8344263}
\pessHexLine{752672982d9397329f81841d0d8a1fe892a53afc9cd43433cfd5328e412e532c628148ade95559acc7fc626456d208d1914e20a091c583307b43df67b120d3eaa3210b002386d088b51a17d371b24a70aa878f31426a9c89a9a6318dfd0ec36493e10366e7ad1e0c7dab71a3572d963903dce0a585d9e5d330684fc61b2567a91e277235460a4cadf8955c9454e4489657dbf60bd2499026814c479c61f7e925}
\pessHexLine{5266b68c14e714626a269198707bf59a6405fb9a948a62bdc46a376d9498c94a0b15d2331c3460c7f4774f780939034aa4b0cc7561585529e71195462ee25c33499788a9c9e827917a2dd4532c9337a9e3c45b57f8fa35ce73cf49f3e612df4e85d6f07945204bacbd3d8eb1ef9f20dece4024cff17494244a549688570fe8990d71ef0ba9bf15314db07688dd99d074c29e68e53946c581140787edd2773241}
\pessHexLine{21b1cce812879c1d1c82ab59b824efe1c163d8ee539ff611329f38aeab285ba20680f549c8452c145821af65fa558e5cac6a262b92e7ac8e9c421fbbf5242c5efbe14ce8afabc9093d648be654156c2dab45584c111d3421afddc2fef2435df00b0eb3751566229fe914112db24a10ca008a419dac7d3720f494e2d2fa0bbbc333d991bcfbd3df5bf1e8c0254f2f2e265dfb70fea868dd38c21a2d5c4425c484}
\pessHexLine{de7687df241627d5bb1fffbc69f2b1bd557a9cd384b369994f8b2cd994a17d3c311b4198345987870a1783c6e7bfffd54d461b702cdc987d16d40206ee052f86329f3f3ab3791c17f94cd17e53a42078a79406bde2c8528c5d8544d921af2e121997216f7241655149e4afd417be3fb2b271496c6bb9676a9629281bfecd2851a49d9707265939abf9f2a9fdd8098f4a888423c4dc4ddea979eab036dc7cd22e}
\pessHexLine{342e1d65c2f63c291611f2c625d3e626ecb93a6d17918e53ba0c87e1b0adfdb06606f880ea8f24ba0cf7c37d9b321cf136f6b782cb1c8ae33c0729ac36cc77dfc7766632a4a8e6ae7671dfe2e97450bb990e6ba6dd6c2c165277ee5414d0ad5b354e45fcfa29a85f1a64f3e6882d79518ab7f46652dfcade94738ddefdf8973affacd5b9f0366f5a4b7aaa93a807f6049a9a324dca5aedd07e20a14cf4f015f2}
\pessHexLine{b42044a264b7400e84834c9602d7411423aa708be4d0966f973c36c237100ee049e326a82a7c47dc0e900eb83fd4c5fd6ab9e062c98887f3822f885ae98db8db559e6e177f69c6752743e1619aa6f478299b22515837dbda17b70d589bbe1be9b24d8930715101136be67f6cacbf83d2d2f5ea5befe1b22d77715409666960efbb9ffe81ffe7817af7d33f031944f8008d2599d367bff9dc7d8fda04aaf3a7c5}
\pessHexLine{15af3654095a5983558d5203263ad241c69f8132fff6c335d87dcd040efca45d82b1d92a4c3d6691d4ff4724b5532486cbb183dd9cdb8572881e0e3932185d68193f57c54c458b2ea47f29c10051dfa2304eeed211a2f6230be00c4eb6182d8ed1c2f43abc62101b81976d6b4c8a545a010c2f01b91e730b64746229101cc0bb2e3bd6dc0d41a362e9ea3947005f7d00e3ee68a6c66b0e1f51a13bc22b0633bc}
\pessHexLine{644affb4cffd4dc3fd6d7d6d784c9fd37ffe663602b47295d9100abb8c3b5f8db880222ef37bfb811321ac0020f8460ad90c9a1efa0118855984efb98dda1f50da82957f700019751d0d0cb232984971026c88c9740d912bc3a07a5686ee81850e9100faeb479689c5681063ea5ff372e5bb056b2c7304b4b16bb019b4ea6ce0060f2ef43614b52274b46cb6b3b64df1ebabd4d4beae073cb4ba4a8aea2a57f8}
\pessHexLine{0d96b45ecdbb37c0ba2e576ca3e31d4674cc0dcd7107c33a96c7ce08e436dae8739b2c289b2e732a6b7ff5b06dc977e14e68db100c3b80d5f7777481b5f24dfdca65c6e165cb445f99a01111f8cba861eb0b871c44d411b6769a445b1acba69222fa6c24f6faad8d236a3733f7b1f57d7fcdfa7fcc3eafa5e813944a4ce579c0be34c091a51b358890bb3883148d70b5a1a65d3b7259efa8cf628dae89a8eab6}
\pessHexLine{e16403c69b6e969c83434493dbeddb5031dc0feb4577a3d21e799fecadefeccd7e46358f7c265b963f7f39ff32f74dff5e2348c0e01c9069ccb309b4e2d6bdd61e5d0f83c3ae92fb0583fc5b79c9fa68ee729e8d6dbebccf6b7c4938266b8bb23d6f7745f05de60773d71fd859c1e3abaf8a1adbae473709323ebb7fa3da1956e866123789bf4d2263c69aa24d895d928fc50a84d51d14a861f70eab6cca6ace}
\pessHexLine{3a4698e0c2c16b2050da1fee79f9defadefebd7ef2ec99d4f1e91e0df7d64d065d55bdfb070deab114533643c130962a5e4a6d351e4f8a255f573c25941960ba2dfa7e18c999d568a75350b32a477aadd1fd5a86185703a4a88f4159bc148e4143c2c5634b275bb1b6148bd3289fd51c76d71d6b3a8ab4e1ec4603a64a98b5a8c492388f70bda6a156515e99261af7d12c7a5fb0206dcaa5be2258acd9ee784b}
\pessHexLine{f752f9da1b7bcb3444a73a094f5180e0f33011790158e9a10993b37cc173727bb0cf3570a7df6b3c7c27cfd31cc5950e1d2bef7d68e14e38a1a59e870c56ea34e94d6cd8fb3b35b2ce1c5b43b1f7aebc0d58c1603744e3368161be9dd8b478dede6da62986ac66525d99e13daea7991d9fe6484485182da5489a5169ddf0d8cedf4378be765d69338fb9aa23453df98331bbb900f08fbe2885ad34de8d18f8f5}
\pessHexLine{7572fb8e1b5d35a8be4417d50c2238906d27746a7e73b9a90c570f82102aa6e903c59c072cc6e79fd1cfd1d404d7c0e15466363c7401778b7ede4b03620785d5c562c159d548659b532442770e4bbb66b23d7f37b8ff15b7ae8b525fdc549fd10774dcade7263fdfd3bd098a0df91df66e62599c2de58aa37bec374e4869de541be6f42c17b6ba98f1ddddc62d70700431e74d617133e3bec4f5a9f50f932ed1}
\pessHexLine{799ce006623c446363f012b84c2ec61693a6ab0f10ca6ee08b2a97482dc6e2ccfe4295ae828dc78dd736645a5950979c34c805f3ceb1ed6d035570d5a4ee9a54414ca56ae4dcc4375ac136bd93771c330ed8603b426e1a833b7237e5f6a066eff0460194814a5184b23ae51be9e38fd9b592ef4267315b5240d84df8b6832b3aed1a1b71545bb8bfb4e1492b6cebcafab9fd35d06272332a7ac137b417b7bfc1}
\pessHexLine{b600c48befc57e0d42cc832ba9a63d29a68f739b3335f8883977a019cf4560448a8339e371f3d5f73b67b22f009e51a39b8ec5febe5c359c18df6c15f4a64f31827547d5562e1e9720698e6df76b45834893a2c844941b3c31698f9afbce2f7e87b6fb16300188c2bfb23bceb7d4a861dd6474738dde0bd738825b57c5fed6b4c5eb18d59dea5f317b693dd7105e097fae822e4d416b84721b9aa1041fc074e8}
\pessHexLine{80018bcccf56476ad6cab1fdaa910bafe00b71ae69dec7568f97b99902848c41c7667bd0ea1d745d6f8a4e7fc5a4c0a8996e374eeee457274a02ebc6b02c2ab8b29dc8dab11c6ab5f9c95b17f4bb672fda9fb2b77e2db77f4b0172340a201864c847d5fe6e5eb9f9301434fbdd08992cc2849053b3ac848e648e75f3571955efd78f0d17c13ffcb722d51d90405308baa1fc3f8505fd8cb90342f86039d55687}
\pessHexLine{bb820ed66e0ec0dcc9ce0e08315cab0f8d43629a57374e7253d2461b98c588f521d2d9f6cfbbc1eb7530c0020167bdc18027e6cd8f2bfc645676fc75d67f01504b0304140000000800000021001f45cfa62f040000230c000023000000416e616c797369732f515241434d5072657061726564547269616c586f722e6c65616ead56ef6ae34610ffaea7987e93a8a36b02fd1270c10d0d3d68935c627aa6c198}
\pessHexLine{d56a6c6f23ed8ad54a91efe8b7d2073838fa407d937b92ceac2cdb4aec5c52623088ddf9ff9bf9cdaabc30d6c1488b6c55aa327e773d3afbf5ca62212ca663ab44f6ded83408de1c7d0317c2a91ac1a2481321ef406967c02d118c550b45162013096603ba9059952abd00a141d844392bec8a8e952383412eca3bb827b3749d026a27f422c39c3ee05eb925608d24edd8790c476f022d722c0b2111ae7ebab9}
\pessHexLine{e9871804a6400def2aa15d958ff2225373252950b3393ccb50e8336565a5dc46903dee3ba36cefbcafd6ee9528d0be573a35f76325efd095c0f518598a3347a7e495350b2bf220d0464b93179513498650a2e41082a0443733850f2717cdcf28ac4b509099e3efbfe35f101456d5c22117d258ccdbbcd9c965e5c81c7c4c40c2297cf9ebf39f707b81bfa335904c216cad967475ae34897cf9fb135cb69ec21f}
\pessHexLine{95fb0d25245104a701d02f430767703a84b9b2a5dbe00ae1fde9308920f44eaf715e828cbc423fcb758562e343f29a67b1342942d837488ecbbeb5cef8058308eba023187a2fb0d66f63f945952e36f373bd118b6267383b0a3c5991465aaabc00a3b315dc7e2dc2c1e3c8a664c2dec36dff66e6fb8befb011d2c19811e48bcee6dc9a9cd567be676741500bd265983f4ea8fce35581040dc5e9e80b26d30390}
\pessHexLine{6da14e71dec23c31f69cba0777d19c78249fc4346cbcdcbfff7898e8688d72c85aa1fc56465e73a3c192612bca9f93880bba0bcbc67d131f4783b0894f06fc15d174e53420bbb9edb4a0d2fb9bb7cb6aa6f41f3c07f54bf36bb339afb41fa2f8edd64cbf6a9b6eeafa83c2a4d01a58c1123778d288a631368e2a63f4c28eec82baaed2f001863fc087f8243e89483c3a787decaf99028f60bce4d9ce281c4c5b}
\pessHexLine{0a9b5c5e832a3d0d66caa12516d42d4fe655e65491618316280ea643ca930483b22a88a7c882646a024934a8522e235b2c3d2b6e59b34fae9e10b97f5a27e3753d5eda4035c9dd387619eef65157fa3d5754e3e0c53cc2756cb88efb8735330be2ea6ce4617e3ea3b4bd8e7982e93ad0036d514707aea0213cbb9eed5772268db584ef2b57f4015c9ded1a869b22ad19b1a6f18e8f07dc0a2c49b37880247b43}
\pessHexLine{db51e57616c82c377d439f959e9b2c7d10c39a0b9f814c5792e9d6d4935a6d196871e6b40dd9803f2065b9a44d8ff01ce45abe7aec2211f44a09b69be3e9168c5eb8a4f6f409ad2aa27c80a5a091a6213f8527027b4150bdfdf7ff42db2cd1fd02afd346005fddb93ef5412f88c183574cb7799738d8a23f1344832b983dc870676d74fd306dd9f7adeba8b6e4442d3f144bc58b98599826b27d392a7e8931dd}
\pessHexLine{3e7a8efa8332c870ee2055d6ad284710509025652a7e9e1081fb9dc3347b802094ae4d56bdc65adbdad94f0f0f175bbdaee27ec61aec3f9ef6b9c0a379bb6e8b19ad1e8919951775caff7d2fecff00504b0304140000000800000021001faba164ef060000591200002b000000416e616c797369732f515241434d5072657061726564556e69666f726d457865637574696f6e2e6c65616ead584d6fdcc811bd}
\pessHexLine{f35754b087901a895e8d7358085102cb6b0386d75eadbd898135d6440fd933d35ab29bd3dd9c91725a047b488e3924b7c502410ec9dfd22fc9ab669323c9a30f07394833ec8feaae57af5e154735adb19e9e68515f38e5f26fde3c79faead4ca5658593d354b69a5f6275db5903e5137d63e575a79f964266b25f41fb49a1bdb3c3b9765e795d149f2e8e057c967f45a78b596d4f5d3c45b94a8d59f042f22a1}
\pessHexLine{2b6abb59ad4a6a97c24947664e7e29098b37c256e4add08e7726c9b71816a5ef443d5a2b8d76de76e5682bce8baab2d239590d56c5c24a491be5976c3da9052e8d59a91612168497d4069ffb5b75bc53e970913262404e346d2d6d4eb887b2241be5bdac129c633a5bf21916ab97c22eb0d91b00868dfd91bac720dc85a4f3aad97a6f4da72ba5177972f02849b468a46b4529e9f4d9dbb7d7a39124a6959a5c}
\pessHexLine{898f8a4ed4e2eb56e2c2c6ba7ee29b4e68df354feac5f81537567355f6a7c5c1d32b8e0e43c04b56dbd05d35f776a9e6fea9b265a7fc38c688bd92de226ca702b778a7746536cfac709d95f0c2e8d2346de7c5ac96e464d913a2362562a318705d8e94188f3d51fe8fb2a454d3115dfef4f70c1f6098bf6825a5714e63f038a1613c37f367ab4ead29c500a5d30f3acbe8f2977ff7ab318be1fdf8e00d3fcc3b}
\pessHexLine{4d051dff8eecbcbef670f9cb7f92642dac0a574e57c31ddebf96df496b68f53d13fa80de4851055e544a2c0c3281104babce0914b16acbdf1a9961311b691263bf31b6ca0981aee43cb2e234b03f44ca779564f72d9d6f21b8fce9cfbdcf69da27ca295b3a15ca3ac09137a2a5941d5167f004cbc2c261c910b715a6f343fe37e52de1c25f5b51d6f295a9649dcba6f5172f34ae8c34f0811b59b0056ba3b113}
\pessHexLine{81a4a770bdec96e12ccb5b6bc0544060ac6c76fb58c8d54d37c361bb0159f5b6e998aefa6fcdc28a669c3c3aa6d9058c747a6eeaea164b1fefc70e48c8c2d221be89b6ad2fe82be53ca35a8489a296738f39f00d2400c6051eec86dedf84b8e0f85fec13c20ef7c236a61558b30d7594c8af7af109494429301a5048d7f81687bf4360689565db91e79019855433f6875e2156d48c0971f997bf018723eab7ed}
\pessHexLine{d31a4f973ffe33c80f76549446e1fd563512fb0265ce07c6dc017cbe0689cfc3ffbdc8883b653fb730bca2b9a841f7f407e9436e7eb43ee731f62fda649e593957e72f7425cf29ed35f54b5c563b582d66ac920e1bc0e2f37d48be04d72885f8aaaa93afa19a7cd9ec26f176201ec8772fe85760d915b5003d401e38b97372e0a443dd24a3c1adf7b75adcdf6168ffd6ecd94f1e148722303a0a17574fe4e64c}
\pessHexLine{cc14ec5cf07733ffb523d7429e59a9e6d6a0ca4994a452689a49429da8c505b46b2c9bfa7a2d67350b358c056fa871578b7990baeb1129e2e62216f802612f15c79825a11da3b264055ed1e55fff4553fac03cdf15a85eef963cd308e742440e87f05dfef88f357c33965248b193318102c4940e759d1302258215accd480faa7757ec6fdb4beb8c0e4642435c857e1edb983bb6e09ac1cdf4f0d134b8ff73f6}
\pessHexLine{a11dc9c35a731797bfc71a798eb62722bf0357cee39600e89a96eb2469ad5ab31f435c86802cd8a0e39aeeafd4e05d81507a2d2dd2fb884e8ca907b8efa663695c2843712b9bbb7b035fe784b39e533582d12b747aff496e7b1414230f4de4b63a3cf0606c580a507ac9e7bfee1a0968def64de09ba1e9838e41af38a090fc8074da370c796b58ae003bcc2c422dd9e6e18d3c72dd0c5da0575a122aa9d2658d}
\pessHexLine{34afb805263136c2fd81c8cdba266313a650f43074a4d4c8d07c5523c463e70c2fb016ebcd464387e4815b1a4fe0d082bbd92b191a8f7a87741f505983b2ae10d7fa4890e3259ddd4e9098942f31fc39fd965ef21a5e7e86877678b340dbf2f2562aa5697aedc8a76852e82c43683b48d48b6dcf9f477b3419f2f681fbe2b9b1b5beda6dfd9c8d852e8d80848ea1878203fc782fd59369c6b1a5c927d13e6394}
\pessHexLine{06e387d32f688ffbc93a772bbc56018ebd1d470e39b03d76324acc8333281b53a86774c9cf0115595d8f6ec1047321c088e0f26cdc52019d070012219c7cb21c44a71ee2ffffa01c51248bc654f01067e3b534c75b0fb2b6c0c72ecffa9e032f0805fc025577e92427fc721bde518b9bae66cbf860ac815d3a43c5350e2dd81ac537bbf9dc4bc3e912afd5fc8ab451152a6e7c9370dcdcf4f5749f2a5982d336}
\pessHexLine{54dd513ea4efda7b12b968a3ed62c64a704fa9edb3b046f3d6f444f9b8768d2b36bc225cefcbfe6eefc2e59b584a1133cd218b6f8efdaf01e19d123988f78d393ad961c7e49a9d018d7062df534d1ed481cefa0d5b4e3dde0371f69ac96ff63693c793c3cf1f4ff7d2cde430fb30bd974bb075934afdab00ba1faece6859a1da7791e926f2aba3e355d657ffdf179f5ad3425b9de5d34fab688313ffff82866e}
\pessHexLine{91ff76fd58f15f504b030414000000080000002100651ac9500e090000ab18000020000000416e616c797369732f515241434d5072657061726564576f7264732e6c65616ead58cd8edcc611bef3292ac821437996f2ca4610d859033bb20409b6a595d6f1021656440fd9336486c3e6b0c9f99160207f08e05b1020c829f02587e401fc04b9fb21f649f255779343ce9f65c087fd61777575d5575f5755773a}
\pessHexLine{2f5459d1652eb28d4e75f0e2e5e5c32fae4a598852c6cfeab92cd3c84b4f09bd94915aca72e379f7cf7ee1fd929e97e934852425229bd05ce8992691c714a979916632a689882a55529a1775a53defcb445225c699a4189a62595226c632c322d2f558cb8ac61b4a2b4d23a5322972ca525d05c4cb5a958f555da6b2f48a52c5755451ada5a6ca4894a5d485cae3349fd21876951b8a6120b4aab5d552ad14c1}
\pessHexLine{17c8c9bc1255aa72ed2562298d022de612a656720ac3743d37aeb8ed481732aaca7a1e7867f73d2f87a82e4424e9ead1f5751f24cf5385cc4947f813d3289d3e2f64290083b61357e95255975124b5a62fe04326ca5129f228f95cace84a40f81a41c8e4b5e0dfa51dba49f358ad9e886c298163ae72c6a3b6586a58064f3c2f9613e7f78d2a631aac347d449f0342bafbcb3f7c1aacf13932f323b5a695f6f1}
\pessHexLine{6d2459f0c223bafbee3f806ac411580f39161a96d02b37767bf7dd7f3de09e2e45651053a59c77360cd3fcf76c0ae0dcddfa237a5ce7c6cae0e956a863ab31e6025bc20a84a054b4a60d25129fa2283258526469d5d9e1d52dd660962d14a47288bc3232706d68760e32994fab24ccd3cc0d546226c337b254ee3b2e55e1beafc0a6603e0bb0c1a3c59010691922fc43ec401d176f41376657a4f26979594ee9}
\pessHexLine{ba1e579b42064b3e047237048f1675ba3c0046370874f7ed9ffb5130ab023519a5c7901a0c1e0324de77dcc884e964b285876d0f2301f1d00fe64569dce0e81e0ad64a7762dd9a3624cbb987c05fc65f32d37410a93aafc215d61b36f89e77800633b9d9e7de029fe6bf57cfe4d7809c16b70709692cedee6c8e4bc03aa172d185c2a28bd1b54f17661db05bf3b97287360071af718e07933aa7904998e69077}
\pessHexLine{c4a08b4fe8012c433248e35adec8749a80f86cc5bae5a2490e4fcca75a1bcf0cf160c8ba25dfab83e60e7779d01d18522eaacf58a8e5ac7180b309a8a8263826260f055a6608938ce14743be275bd43912e1c4a5a877c37c86c1af917768d1a24d83e380fb346bc185e0cf822feb6c0036acb3c7f766b8133ee7d85556eb10e97e82fc7fdb8bc90132f8013277c8d9d19ab5e9e4b88b4f8c23ec7da0abf8328e}
\pessHexLine{1f26a23ce53d96dfa399ef3b43c372856cd863fa2d890a1121926bd43a7a12e8cd7c6ef30007e753ae3f9adeba507cd30b45d1c4672f72fb41ea548187700e8526b8126969334667f2b1a9b83a88edc6c54f27ff8cabfb992997ae7ca35e46a946f2a64465b146b84cbdc4648db4e76af519d76adb0800161d10ea6497a616895044515d72fd1864725251c9fbbe036b5ba88ea271d92a3e1c4eb31de03c326d}
\pessHexLine{0d59f88eea834ef00ab3d6df19330b307800fbb191e0347d7eff8131fc5ffeeb62b7c0cd2899e1a3ce2700b50311c69866bda36d8da7d9b07fe29dd134bb6d0978c01c343d61623a875d3ab0da1e218cf73d11b3c569d2387476461d3ec64b731c2c99ae5a2e0d6496b551e53f8ccf07386f3cf1deb96f69f834d795c8abd4b51c54a202c5323e73d4d4ae498a53e8ad90451c3755d3999a5ae5a1498cb9c655}
\pessHexLine{ae9384ad3ce2bad03dae86b9ed8639eb8cc538458ade1c3ec36f6f30f8252a31465d4da69b5b0be36182dbb9441ce9894e92b7593cfe498b1b6a37ab7ff7159677437ff7edbf7b71463093179059989907f4dafae266dfeb89364a6d303f342b8e0ad360e48e0356f0bfe7467ee494ac30f2a246b4ebf925c29a4ed2c8f4e8c175c5e1bfe155476570fb40fea20b3a77da96a7b50d9e70aa5ad0fffe09c5ac79}
\pessHexLine{7952f3d26876e927c34d45305d4f45ab951c1f9774a169450d8a1747016ce50a96da3d5058dc0a18357b39ac9d2ef7a6cd36667ee4a27eafa9f657b6f406d27cedf600f33aab52c015f11919e070a13ee268091afb7e13ecbbbffeddc6e46753c8ac69d51e8f1a487046692c45f694afa0ac8456763972f3af3f6cf4bd6e92ced6d4f366ee3e9dbfcf2b5c6540f3518aa98c1f2d7185a481cb14cfebaad19f01}
\pessHexLine{dd535561444b9f2699983a85d4a64ea732525966236a7d1e14ee6609f650dbf99bee7e605a1b9b6afddd02c3c630a10a63529252a6704729f932c01cf8e17bd3426d4b1450289af62ae159163112bfd9c7a9d98a28eeb4703f7c3fa462b8cb4c9b0fb9a8156a1522be762057e59c336d67cfbb3ffd015b19b89d7d48da7603e8befd980aa553e43a50a3b7ea8fd6585e66ac6d8de34d216137b4edba6da2d992}
\pessHexLine{4c86fc474df83f95f33d6bd35a058d83f7bb7c83e2b63bd891eb20642411339da8954b6f06317644cde554f8ade18535fa35ceda7d1a7cc0276e74929b5bb71acff562abe3e2c797b5780cc1f3bf918bc6909e898a8f1db7cdf321f582d40b935dcf4bcdde56c2f61d71ba6414715d99c0f94598ab3c97535c3f0d5819f7cc292a40eb3c37bc5cec5dd45ee288067a5182fe0fee8df65de50123c37b408c8386}
\pessHexLine{5d32d9536f62b105e081cd64f75c7d69a45a1be6bb8979ff96dba44dbb207f87054d22756ea66fa4eda40e1fdab6c2baccdfa56ddec59743d4e1ac2d1cec3b7a1824380b73f7284221ce4b4b39abc5652b91854d4ee9b538ef96be10b215a1102f0935138d4c32b67666fc04c2bf8cd39c698c51c617d02ac9b7ac13710ce3ac4dc90b57b0b7b270fde377f51bedcc0ec74c9e4b2d796c4a191cba8074dab305}
\pessHexLine{3b064a26856d3a2fb9499c2301173014b5a79453b46fdc7083820037527925d2dcbe3b1a60d404e0b976f257da9456d35536f7c067fcb6f8b677cdfb0666a5b121adbb046eafaaf691a8fa4a46e464f89a6747023501286e1c91620b3f95b906bbb03badf82dcaef3f11f0ee275ee776ec489acfed6d91596a469b0ee850f7d9fa69f45f18379a45fb4f7bcd111973434f83377de7f7dc7a639ed87e6bce4a03}
\pessHexLine{49735a2c53f6a008b3ca2ef383aa14b906879afcfde3a7e94d80838143506d80815d4f16187f9bc4241bd1be05baf0548ac393f4df361a6c863da9d084d2e55f158772618a119b625059fbc7e736be797ae83c91366f9172bdcd3f315bd805c6be0b8406d33583d38a6e4e896e9c281fd0750b0d0eb5b456c46e6ed3ced9f14d9b7a92d83c8d34506e3c4fe631ff1c7a42ff3f504b0304140000000800000021}
\pessHexLine{0039271f40e5040000a40c000020000000416e616c797369732f515241434d52616e6b457865637574696f6e2e6c65616e9d56cd6edb4610beeb29a6a79235b3a9d59b0b35951d050e90048e1d23400d83589163711172c9ec2e2dc9ae6f45d0de8a02458fb91468fb04bdb76fa227e9ec2e2951b21d253d48a27667e7ef9befe38aa22a9581a1e4f95c0bcd5e1e0f0f9ebfe0465ce22b3ecef10431ed096f74}
\pessHexLine{343a396187f3b112e96886496d44297bbd870f3e832114c875ad3005c5e51b503811daa002a1e939a73dda19a399224a48159f6a06cfd74e8c85d13d6df81c4a0926434872aeb548780e8657484baaac2759591bb7abb0e0420a39019ef2ca660b49568a04c9f183873dc90bd4154fd0e7ec8a3aa630abb4cb8a323958c6e8946ded343c950627a89e70a18e543951bc80c72835ee0be91f86f9a454c264c533}
\pessHexLine{3e85cda638ef2f6b2e4d5d1c29acb8e2761d9e50ce068763cc0597a7525c94aa589d92a54ccaa2aa8d6d3c684c7c832fb9126ee57a087bf06a5ee10d9c9127434f303ceff552bc00745e900cae53fa5afcf0eb0d2cdefd026df24348ddff653418f600be873802a6d0c00c06dfac36193765014145f8d8f266219c9dc3f5cdea8485ac80aad4207166e82c6d01e4689e52f017f81daa92f6f706b078ff275931}
\pessHexLine{899f2fdeffe58c56410a3123f8839c2214210417b504d1ba020882b6a6c0c51061683325d821685a7b52d62ac103a1925a1826648ab37d9a23f216b28ada8e32a5c41b7f00d7d2013cba4469f4de00dd2f14114fecb23db93718bbf33761af476356d298018d1c41d2696b50d153a7af21fd5de65a85cc1f186c8e1453545f657b329e534a946ded00a6b529cd91ebed12099c51521b78c44d268c79db0d0c44}
\pessHexLine{d68101e2ad38686235912d9fc359937c7457cad1065e4d169de5a6d3b7373c5aedbac8ce379b1adbc2214831a16c1f6322523be7a3b7300c3fdc6f57c0b7ab484d678654b675d641631b0c1927e91851003a3758ea01b3dc5a4bc81e38a9c79a2487da4b2189c205858bc9879ac2d9c88e9947ad49a6f2c4ac3895b8c9cadb25b9d5ce101d927e966aee396c5d546b74a5dfd8ce4910ae73921272d310819d06}
\pessHexLine{8b7ac6762397836711fd0de9ab6fa7608946adf904637cfbc1a607d9c69c3729b670d8a9ab6d9bba36ce3364ce20a859978051cd56c4a33f7e5a303dc6a454a90e07fe6c45a9b8fa21a32efdf807d46c5aaa378375679f442bea8abac823fa782e6ce392b0dea971f794b992a7a65ad677966eb40ead29b913cbe524e392acfe5f37da5804f3fdbde0060ed742b54ab7b311b3e03308bce285b09680ddf972bb}
\pessHexLine{ceeedc4e341cf8d4e24d91b12846ae8a88e8c8ae489a620ae3e559e10539b1c83c8aa34771ab51fffcdd40969472a2866ae2df12577e4afffdadfd72545856794523bf56da15ebd3d2d662ac593f0ce1b0819aa2b71d0c3ee1ddb1776a8b0c19b14b9e6a8774f3de8a69461c60f700d2bca9ac9e381fce386efc449d25ef2f3a64fdf3af7d8f3b073a32abe9f6168fcb5aa61a8229b1049e11696def88cf0dd7}
\pessHexLine{2db3ed63baf8e977ba97e52827260b3d63d7281fdc753724f5f71a41de53c8d2f04e5d786d59b074bef3d57d4cfac8085d55f114a0dc9b1b5b7badb43737966245d2610f7ee15abe6f5b41d978eeacb0a3e3045e67b741e2d6786f8ff37a2945b63ef7a2f998aa3aafa2c14a8f2b57e44a48eef644c46a416ebc7534b3d7519c5b821ab25daac813f6ceedfe7683be336834c78eeee2ddcf23b67bde2e2d3577}
\pessHexLine{44c639324362ab2dc7ecf8bad7105d1eece7debbfa7f504b0304140000000800000021004da0cac87e050000a80e00001f000000416e616c797369732f515241434d52616e6b6564547269616c732e6c65616ea5574b6fdb4610bef3574c6f24c0300fa097340aa03a0952a07112cb41801a82b0e28ec495c825bd5cca92939e5a04c8ad28d0732e3db4bfa0f7fe14ff92ce3e288a82ec388d01dbe4ee3cbe79}
\pessHexLine{0f4551954ac350b27c538b3a797d323c7af14a61c514f2a31c993cc1b45ca1da04c1dd3bdfc06986508835f23b8a71b106858ca302263968baaa91a934832a63354243bff690154847243f6579c0385758d7502a624ce0047336c5dc12e6e5dc90002795466a29538ca1916256aa22df00fd03b4586a4c75a962d0225da28eadfeb4ac3609dcb91b48d257572c4578f57434ea9b1494154a78dd30a99b625854}
\pessHexLine{b998914a2dcaeda1a3ec1d3d679c154c711859f39eae316decbd7b3f412139ae9de8b7f45c5e1cb1aa42fe9ce52bac7b47a76c9ad3d11394350ef379a984ce8a53561156faa31ca9137b2454da08bd7b716acdad03499e298baad1461a1867101a728a9e94950556b0f57312a2a7c8740df7bfbd677ef60828b04fb0d21998db20e038db06e9a5890dbc1bc24338dd54f8339c3d1352d3130cc7102a26977433}
\pessHexLine{84ab8fbf005d40e86f93d438691845db5b923008a023c0f346ac0ccb304a34c9a9c1084bea4d510441a5c48a699b33a5c28230aae5c42abb06c9d97129b1a8f4e696b0080961a91cd187dfe1fbb2cc0d56a3e82d05c282810a063e8f5fd03984b3460283c163ba08fb0eb2e4cc983b80e986a41329ae35ace971ba99a454043564a4609ddc4f5694d88fa00f091e7df7d882aa4551c1598b23eed4c73d8db1ab}
\pessHexLine{8c381b07c18a2961c3ffee9c345cfdfa07f9e6187f4255c2f9b8bb0d739c6950629e6922fb51d4dad0461072aa3305daf1463b0cde8f26294fcc6378fe70701ec18e1ccf4a42a69e1dc21a91d79e0dc2917ddb67898867475196133dcfaf3efe6908931ce55c67242a53e65cd1b9e56d2f3ace2eeea15137f41de57aa06397dec632e427d4b220bc241d549f33208e9079e09f97e4f259132d3fca305d1ea001}
\pessHexLine{e78af0823adcb1697dd368efe5323e98474120649a371c813c434e1032684bc1b459570a7de00b03dc3685916d78b7f4079961d3ce88351ca7e4d8fc902956e5d45b74090b18583ec7f952fa6cf13efd2c7f4402da5269e4acccf91e82562a4b53ea4cc877ebd0a53ef8f1618f3addbd825b915316c983c335774b0f91c07fff017501675c689ce0f9c41265ab78ef75ef7adc95732969649df5ebf7a9e97fae}
\pessHexLine{f34d681ee41b7f629f27a60dba6327a63349b3b937eac1e09ebdf3e87ada892a6e1dea4d9ca4a552341f0e05a78d8bcdb6b10fac53f85509ee258149f46d7b87ab4f7f6d831267abab4f7f47a6fdf9d667b08f5bc3fa477b717050ba40b4ef9de75db16b93513f481aa0613b3da2eba7c7437843a44c9996b2534fc3b6e0695ed3f2e1d68d376e2181f098b68415b64bc02c777338f10b0b31df50d1d2f24eea}
\pessHexLine{3443de986ed8ab6b93c2236d86a1cd57a7e2a68276a36db96dc799795c520b751544cbc797f6063bf71666ee39a816078504eb6b0bdde5c5125626f20b92d4768bd64a2abfddfafdb2e611c1b2cbacb00bef244a84a4ad90b6cd0e730ba19bcd2687f62db9a93a7a16654b935e29edc38a9ee931474dfb00c9fefff690145aea1a9b33a4e282063f1dbd874b33c2076e2fc03523747bd6ba667183cd6e9f32b2}
\pessHexLine{ea264d49b6c85a817e4359b8f64f2ea9c800e49d4be2bd83dbbbc866f8b54d21f6b1db2e75f136295ce51a8f9a89403eed36ae3d70b7ccbce47ecc5c45a4199373f29198c1f2d1c24f042a4109b5c6aafdb418958d32c37367da549105431d0b30272ffb972ea50f889c2bf3a1446961397c3f490447a985deecb4c5ad7d5d5d5404fea6a46eb6016e4c5287cec6c860b27233b64240aa790374c7835fabc1b5}
\pessHexLine{bf9dcce9c0a7a59cab67f446d9d5e2d9a6d5d587df007d4ba68f2cbd3bb39c9f262602db96af667910a0e4e6f7d067db7f504b0304140000000800000021007d9944fb7f0400003b0a000027000000416e616c797369732f515241434d5261775365617263684d6561737572656d656e742e6c65616e9d56c16edb4610bdf32ba637b26018bb47a334603b0e72681a273260038640acc8a1b836b94b2f971295}
\pessHexLine{a240811685736cd1f69adeda7e417beea7e84b3abb4b51b22cc7402d18e2eececebc79f366285ed55269383b1d8da2733629f142aa6c844ca585c737ce4678dba2d09c95678cabafd8dcf39e3ffb0c5e236b5a85a00b0496650a9b06265c37c0446637f55c826653b739c15c92715ab2a6e1292bcb052864191753cfd8a67489674c6304e7b4cc79a9516106c7520928d91cda86565c58c78dc5487158b96878}
\pessHexLine{03b92c4b39a7180baf69ab8a7c829ca102ec58aa29900d201521aca5302161c2cc3dd9ea5456d844f0ecb927183dd52c4597f4db774727afdfb1b9e3a3cfb5221a3c59a38026a52f82c7a76f6a544c4bd5b883b72d13baad8eaabae43925aab914e09c9c7698b61beb77c845861dbc40d1e031e5661f8ecaa9545c171511bdb573ce6af4841404ba6eb5a91851911a8f2ef6c98a5c6fc614b7e7df5cc2019c2f}
\pessHexLine{6afc16ae5e72a1e9092ec770f50253a29b2c4e6fedfa6b29b0aaf58216ebcb7e5db006c9c1485365c077b08f2d7797012c7ffc79f74900be62e2862e5ec2f2c3f74081c1efa347295399b1d90ce32cc9ddb194a5b98d3917d8d0f6f2eebb59e860cc62fbfdb2e435f815533717c409d8407500b3c0f332cc616204e35f9bab3ffc1ad097a1711bf9bc2071790073e4d342430707319c10a925769190aa1add82}
\pessHexLine{bfd511916a850de8c05c43170c0e12aa89c0e92e3faba3646d4c1235762456a0bfb460628a5051e59e8c19c4fbf68e9ac3d523a609de42429f9ec1b1b5b77d00649198308941c64afe9ef46b4c5bc1738355b62a456b41682d97abaef63ba381fb141ec09bda6a99041653149e43177d11ef9966136655904917ed4733567e79bff6cea4a1ce733a899a4555c1f2e39fbd79582c3ffe1500969433d187eb27cf}
\pessHexLine{cc0a1a23d50a5ae2bcecc0e733232ac26919586562d5d2c5f61623c5fd420bdf76e15a4c2cdc0b8602c98966a45e02c7434db0cc4147fb934592524d1a3be00e40c77bb4f9efdfd0b4934683b641071bca896764c57790612dcd459ab820054dabab1e6cc835265ab518dafb6136ac1df391c922e2e2faf4363c53328baa9b7e45b3d41abaea93c6a468689dd294ea772820a150125ef51b44515d5370021761}
\pessHexLine{a787dd5e9e1679ecba9a0566315838715188a93a5253f0f396863425bbabe9e3436dee061b754f6c5c926d44f9bf0ad6f89403a8f2ed50db571df0644564c16668c5c7971f7edf2ead299f0188101ff665f11196bffd038365e2b6fb54fbd8b63a43615c3d8ab1b7aedc70467a18af659a1698de509f6d0ea48ad57626d949e53adb0db155d352a33b1abbf8d0bfafdc20726f469a78b185b63d06dcabd1f8df}
\pessHexLine{ed7910b663edc1ab3da2772d152391b96d2dd3d8b60ccc1bb4e02fef7e82071d177e3aa16818b59f5bdc3e4d8847735bf5a79d13fbaefdf782203635b6e5ed2bb7732c3de9f5135dbfbcfb8350b3d834cfc68c36f3b6ef39e7cc3064bc253ccfc3cd516424b1d1c916e778735c14662cad426ceaa760a1e12f7cb4a00f4ee8d70bfd0ab8b0bc8eb75cfd5f2f1e8accfc3ff51be83f504b030414000000080000}
\pessHexLine{002100eeffc0e1e71a0000e36000001b000000416e616c797369732f515241434d5265636f766572792e6c65616ee53c5d8fdcd675eff32b6e1e82902b9ada9db86e2d7953c8b2841a956445126023c298e1ccdc59529a21b9fcd89d19db40e31a86fdd61609da97227930d014e87bdfd37fb2bfa4e7e37e9143cece2a555a34b1220d79bfce3ddfe7dc7399ae8abcacc5bd2c5e6eaab40a7ffeecdefdc74fe2}
\pessHexLine{3abd902fe2e9523e97723e4ab9d3dfa4559d97e92c5e868ff379b38ccb0fcb389b258fe24bdde5e983e7cfc38f6456c97bcb33e85b272ba7f5715c27cb741a9ad59e177296c6cb874d36abd33cabc2a7f965f84cc6cbd1e8f63b3f128f655c35a59c8b52cef20b596e449a894772b58ac55f84636fea87e24522457d998b595c14d0b19271394b64259a0ade277254c52b29e0af6209ad35ee48c499ee277052}
\pessHexLine{112f9762992eea4ae40b1c235676d92a9d37321ce12a15c06047caf56cd9cc61211cb048cbaa86de75536630ec322fe701808a3dd2ec4cc4b588c53c5d2c6429b37a14cfe730b1598d20c421a178e7f62883a7aa8867925149e478a6763f1ae585cc4435cb71ab1fa6679f14b28c8124153710de3f4cd50f9700e23941fd602d670d225a3c4d2ff2fade6c86703c8d619a0fd3b24ee6f18667ba9f978072eca9}
\pessHexLine{fa7c94d2535c6e3e05482b02ee6999e78bd0b68c46599ecdf255d1309e2b9e6134523f1410a3d1455ca6d4e38b7be2337147bcd814f2e82bf1f2619ad5f053dc9b88974ff24cae8a7a430fbae133f8fd1170cc1c473f3887e7d1682e1748c1fc1250e2957398ee9eb8faf69fc42705adf9992fbcea755ac07be74d8add7ce79db8733a12343ef5c345baac812fbc459389b538fd9998e39a1226ca81546b71f5}
\pessHexLine{fdef04cee9fb4091555a1f06799a8d8a32bd886b62ccbc942b0d7754e54d7673e8bd35fcfb990f7003e409fcd668807968502a4e05838c5bc5bd9917e2eabb7f139ded000ec47403d3e5d33a062ebafaedef933248aaabdffe3b3631000a39913c8f7078045c1dae0a91c030b98e67b51a952f22461a76accb460a9a87c9b5486fb0db3b02f9d7735e20a5567141af591ae927522b456a793b78f0c3b47a0ed0}
\pessHexLine{fa7ac0fdb8000c2ad4e1c01c07e6e19420eb8c47327729875b88aa8685e3c0ad58425d7df7f700ea3ab89e26b05d1e7672e7ea9b7ff56fbf0b2d3f08b33061528369e8575e8a97d81228b5290da813680545b9dc741542c878d1fd5a4c9006eb20498364ad18a145eb34986e4405fa5dbc5468e3be13a2763fda6ec6ed5d2e6f6f3abc94e959526bd9f40973c7be46727003b69f6e22d0f07519ff4824d3786e}
\pessHexLine{5095985fc07511af176d6599c37b10ef3207ee49f2a686c7595c8149c8c525e85d78fc52804694c85adca07a7dc92020b3d2b61c7973d0dc560e56a6d77a1a4d85640d880180a12d497db49cef8817bb263120a8c43487bf1671ba040b5781cd2ae01fb04ad01108f94b84f7976488505079e8d3382d07c8d5164eef33f15fff0caf958ca230b1642a82e1e4be007123e02d720a00053be2b36a523482462de9}
\pessHexLine{7a124d685f2f1b420fe181319a87abd7d8301a6976b3f0ef67bab5d8384c966d91cb9cbd97f30e9b79eb60e35b56a361cc501be230af8ff77cdbf48a9a5ee9a68d15ddd932ae2af4b0e077125f4851e455ad81df12902405b424c0da8f9ded1076a0e180ad08b105d05858fac0b552b46129a235cd1efa24c995a501698ac066544d818e2275b2a2458f1dd1ea132e97776a2d5c82b5539ec18a2f2d4ec87a05}
\pessHexLine{ea197f8769f6eac179a030c54f1374ddd4bcae98968b6500ffd7fa507730db1649b633e65590c01f946135ccd1850ee1007033588937c93d4b382c0a74485e21a7ce92383b93c850ff28f2a023659ac8b9381a2946a9d1dfb5e8eb13408f5e18ed6be4d90c50941e14cb1b339ee23cc473b66d599d3c88822457b80237aa927528d710815451261d8659e9479e808406c67dfd2b1cb7948bdaedbe6a964c2ed3}
\pessHexLine{ed6bec561213f6f51b54e86cf214e2149fc06ca3169646bb6cb3c3068e806fcd1c6df30b5621ea651a028647fdca310830087d9a64bd414815ff807647bf005e4efc404d0b93068a35e167afc526278fe445fb1cc58e4b668cb4d21fa6ab6292625055fba85354efa2e5bf54497e29fa47c11876d91cf7ddf1deb08d36eeea37a598a04dae412a5a1ae583bb3f43c19a18b706d6e389230b5bffb49e727e066c}
\pessHexLine{ce5efff00b6575be02b143a15306447b3aeb011706f5ff46b5f5d89196b778f25edb5d6cdbb41e7f5f310569b5f5a8abbe748ba191992e983afef044cb1787c5866b15149a6fad67a99088fca746aa585b5bbc3bd7f9bf56fbb48d101b862d61f7546ce9fd1ffe5391b90b9551c1b4dd0d0aaa822c162fafbefd079868229a0a23fa2732ac36ab95c824037de0acedfdc66ab264cb9380d59fd15c11c0ea9ddc}
\pessHexLine{7e97b67c84bfd4be007125e8bb66a5ba212e6cc71dacb0bf0523419d454b895a0d951bbccee45984ba5191c873a6f62d086d8b22d705c4f14eb8e480982e40fc38c642cd9189132197950497c2a508730d68043517010484aeea40c11e71c3c4d95fd49a803d07778a3cd3e657390cea69c75fe8d7de2ed3766d1c13a9e539f01ed97910692d29b60d08c13075b0a32e35c32886de8e4612fed189109b09f12e}
\pessHexLine{01d60a352b583871f5cd6f40cce7e21ce51c7e8f46f1745aca0b718f5347b031ef123c056e656f1b4ca4f0609a104ce2ad9cfef16f9fdf3af1d1863f5f4134a106c3b839ac152e657606a1c0a5d5f96064eb389b49a132542693e12ef6f289fc055adbcb89f9594f94deb1032ca0bc31dc0b4c62b9810df025cc7a2c3e802678ff24ae43b086c4a2caa47bbc4208548b7c33aa56a3ea1b8d9aa9513393dbc22c}
\pessHexLine{400b154aca9a6c912fe7ed8e77d150a7757a91d61b37fe853fc701c280048fa08f8894553d0e92dafe9c69038b71551d97671244a9d448a594ce2005299afde6079da312b7c4f9511a5ec44bc31e5dabcd0b442a7f799385888e7adcb9f014a84cc573518a14edaf5782e0ffe08b1f0bef9c7f69ba3aceb69a25e029084920947504dc651f4072ace1fd38ab436825bd205739e851b95cb0a20a4323041f6745}
\pessHexLine{43a4ef26a143cc4d22a8c0f1fd6d79a527f934ad336650988867e43dc258e7b147383055eb2621bdb825b67744abb11f8e58092d67183726c788a39093d3c5025c0c22f1a9d8e0bfbe78de4c3195088aafa6ac1b1a2066a7555cbdaed807734047501e430b997bd824cc77823305eb704c33f2e04b46c4633507ba161637bb13216aeda4238a2c7024236fbd094f82ce8b710f7f529708622c94af0bf47ef411}
\pessHexLine{40f8b179e9ce6c198cb53c222d918671c83944cfce73b0243cd0b967e5bdf28cdb1740a244a2d7b6a75305ea193b31728a78f69a11ab37ed248dbd36b21119600731458598563ae514daf56f0c9b11f9a6c9aa1e329aec5982be80f141129e28ed0143e0690c4fa8ccc8ae52a6c4b89c086524cfbb807a9b1d8620e9a64d29f23831fdb7bfa647977a1b9b97402b5d36b33a2f47e4ec3019d8b22a7d49f36220}
\pessHexLine{c44140b14c6bfb68fc2383ee3679bd4e282e125f8fe3987acee70cbc7ac9cb83d73e3211fe4b5c9f992f00360c8b322f64596fe0616c1e2696ae9cd62286efe36e97d0bb02419cef221256f49d008452579d0e639f23191349a81078573c34784cd46108bda6575a0d9569845e5f93ba6152e3734bf6b95f7318c96d60001e2dfc015d5fb7cf092822e8392570c7828f0d7fd69bf648749fba03717e155b4e41}
\pessHexLine{8c1b27dab5b2ef694108439f4661b0b4f39222ac7d3c44018d8b9ac0ccc1388a4483d45e15258eee6b1d9bd6c91eea82a2073d9ccef7d318150a7573a8e9190bed032535c931246c827d943711b604df9e42308ff40dca4b4be5e00bd23af4ca0f54af31f51aabd7817e39562f556f3f107f1d714cc324f25c86663a107258184b19cf6529be28c44a1847f32be35dae26c27b8816225ea5e056402fdf3a341c}
\pessHexLine{eea2051ef638f7e86b0fd7160f3556f7b8867e8f2b140317c05f63b6abf48b2dab520456fc7b649c778d08795b1bef7108947747f8b6bd1fe25e9c33926f7fadc3b5b7811d71aa6617cae0b5fc85f62916831a0ca894499f9652628de9b6f832480213a1979710c6776415bac092a816e444dbaa8ea6339e7e0b4c98b8a35888a17b5368ca195f7012bf6da3bf2835d5bd047f6671fdb77263acf38f0193a7a2}
\pessHexLine{74057caf031f885d7f9dd265cba53b6d3b084b28452057111741e84e38382977d243412295ba469f37c471a0b049b3269dc0280d4c971273d5d489928e34c7a04c707ef34f2716a462af918a9ed0a88dd50e1bef8f922c4a234c736b8c220c6af70f8d35e1ff3ccf2a0c6dc97cab60ad57e55806f06343f09cb24a4ba70908db52ba4b08e4046d9be269dbab4c28b72ee2a971724f8d8bab93979457c72ee3dd}
\pessHexLine{2ed04cf94e9ce0eafbdf61277c87af0aac4a5128c5e6d3ce8bb1a6c23e7be821f00fe2127823c7517e8fd5c33dd8836b33601220e4bd0de8b401ea319f0e53f44416f2dc0fb4d5e32c551f4d0cc56c23ce1cab081fa68f21bcf76c790d84c4f24c962144c2a07be5fc79b3a20d936495129cec1912ceeae2450c01824fec861cc0c7c1f71658d0c265394663824a0d844c81e6a5aa5d1229c8bf24d4cdf2e532}
\pessHexLine{add06ce6d00a20623115165ae9e3e450dc5b2e7535d494c25b5b76c5454d8b742de73a9924a80e066baf66a02ef409f3a2cc572fb8166858dcfb534ec34a403149eb68baeb259b3a123c16e32d3fb4a73c24f3c0f8eed958c7adda6133bf7d3ee41c9d6b0a0fa824ecdeaf7dfa0a4f34c2ac96ec419ab7c2b443430b15fe64f7fdcb09be27340d60b78e0ba94c4d4d2717f8ab4049c503a0e30f0a17e1fd7903}
\pessHexLine{f738dd12daeed1bbbc734aaec39d53d4cbd3265dce5533fa17b02f80c107f3d729f2d874ceabf76a839e1867ed1cb82fc1583ea4a7ded59d73d6eb77f070185473c0a98e2400257b988e76c5c699d4e2359c678cd4a6952b778ea3a7ad1365a08867749cd916b8348ad783643af1bb952931bc0d922c485e4b1dafd10e9499207649748887be1b9e98f438feb0a589e3583996461b254041823083a615b89a2b}
\pessHexLine{570e66b24e95c60162e6b8b53dc236483b17a9ee9980833a9de7cfb65dbc6572f0b41527de295189289740f9025d09a06603a4281fc1f848ed2da43c34495ba3a6d78c7aa5d67ad576773926b459140e095bcfe34efbd86d57f8a2836869ec6637f1c7a080a31224b1f2559229a536c94154c95a2c42e63280b2aa3f42a7dda3138de76073409fc9f0294e3407417cf7f8f8f8a8dd76c96d7d99dc2779460706}
\pessHexLine{7784d68fbd430d03a84457b7d3fd3c9b8101954fcb74058671d52ceb140d73e7a80044ce9e21b4fc5f0351bd0bd1f08e0c586605ccaa63eedc1c84c0925c86e9b70f45cc49440598058d92e001f5fceafb1f1c374d9df213eef57ab0985320fe2cce5e57213a075e5fd938f2c25919af68b448e62aa78a5243933ae6034d84bbd041b61b55371dd9f46147b55351c19643507ef5b183db9695c49e0338047570}
\pessHexLine{16fb5dee284ade59410b68c6f74335925dc18115c9feee59d150ed0d96bcc65011435df6dadb2d7ad865bfd381e431557443843bcc0fd003146ca5d8be6d0bbfcb0668abf050e430fc82dcaa61d19bb34f52009d7e62d8a277aa43f9c29d4bd51d741c438bdf2d6af702d00cc401fbc4f5a1ed6b0eea76c5126cbf7b6f019683b8619566106ca43351257959bf53ca654c99f85a42d833950b60117092f29c0c}
\pessHexLine{203aff05ea4172f597f1542ec937301ebf5aac5fe7382efc0ddcf769bc44ed397f810011fdda3ed5f6703fdec313dc6d90c9332a596bb9f4a69e9595a6d66afd3ced5404a91d6be1d9bfefeb254823d02e0633be551fd9faac8760fa26ce6b1bdd7f941fabd072732fd6dd93a2d1ff8013dbda99f5673d5b5ea0731b77799208cfbbf1489c7c5e7f9fd38b159fdba0cb879a01b6e2e870357b9d8b6bb1aab87f}
\pessHexLine{d0d1dd62226b7b937a4de5dd5af5e5989816d8c8105e7f8de616e4cc982b562f08909cf7a5f976bc8ca7a0e0d5413c7a96cff45825022a73adcecb019a7ef7908573c021edb52f3e1602ed263f79f5087ce40197cccb5ff70ae1299768312003597feffdf7df575581c7c7275c3ad661205eb86c6361eee6e4d16c3dc3270354489a5f92c3c52c5a527ae099aecde176aa8c49e6d6f29d76bde64cd70e51ce99}
\pessHexLine{ab00d1de70c129eb464a3d14e2eabbef443fba75fd7a41fb1b1f2912766175d81d857cedd87a57ac3dafebd903999e8181260d00ff9ce8f46aa7df4ca64baaec2b4df951956e2521662f48bbe0dcd555e0062b32cb9b3354c627e8c879fd8c17cee2727e6b60ad233e3908112654003f28acf571f7d19ef90f4463073955b358406c2433dc94884c2d29b062d01b464080019ad7560991ac4638634645bae0b5}
\pessHexLine{dc5062850baac85fbf8904337312599922fbdc665d99d92bd45d1fba7d96c155c26d4536542fdc3a3dea9eab99b324ae1f1eeebbb17dd5dc69bda61392ae6240d386ad9bbed60db6eeaf471eb0522d7573f308efff916bbf273b095ebd4d4e46bb783d20027cc81456ee9d3c202779783e50051d89ec8c6b82a4d1371f76ea20b4f314b19b784d5e90b953d72db7d271f0a709bae5bd3dfe943a93bdd83d112c}
\pessHexLine{f78ac8454744b498f4c9c18595037d863b9ca5f4146d826bce232f5a1e5b6f017febd8d962960c8941c00c5a7539edc5b596e9a2cf32f5197933bfb981ca49480e84406753ba58e15229ed0ba5b45df6e6ffb9cb5237f3801c36579b00f4ebd26f73330a503d0d0c579f1a76c64abc082fe4fd1e3012d7164c9d216699b0d0d3d549c02f4c97f0659c2fe93148625d5fc0d50778c546d512dcdda95cd39d6cf5}
\pessHexLine{4d1ac47eb073b45b9afa195b369fa413f3ac5c82d8985e97f55dd3db73192512988765ae58e3dd51d4eebe7e0328dde09b8d738f948ff1e69803c860ce1405a5628cf47d2d41b08197fc6d86b3260617a99672d454ea6b094d8621fd94d6cbe96011a24342747c86b95081524a67957c653507b904cfb459814b358228441612fec274e954d69752d214fc11083d89bc00dfa0a29cc34e14bed7163b71f8ffa6}
\pessHexLine{ddb53efb5fb2e5f44ede3b42bfdd6f2bfa815c40ef75d23788e2df3070e6388095375ec27b2bd1f11b181506a963356c847badc9406bfc880f6d9cb8c93411d3ed4699a7bd8e13a9a03e9fc9c1200086e1be610213b83de2508d17740d018da31bdef03605b12bd5b7372216b747fde1ddeecb8defce98a8eb94ed1055f705964bc4bad3ffeb6bfa6fdaba3a72f7d50b236a547dcdf1d0611b3deceb3dc3188b}
\pessHexLine{d00ff1a6fa41f41697fae21017a2b97990f6a521736fcbdcdc3a794fdd8b02d2dd66b1edb9bfe5dce0d203ba841dbeb845ccb17b6f8b4178d4baacb55597b50c54e942adb0dd7b596bf8ba96b5444a5ab113418e3fb056b74cb158c574a36a17612dbaba87b9352fec653df4421570783193937bc9a485b1a803e7be5b61fac640df5a5bbb986905fbec26c0926d60ae79a95b5e3a05b613deb5b4f01613ee20}
\pessHexLine{d0a03ed0c88255dde2d9acebd7f42f45053cb4168606e60299ba20c73c30183ad9acb32abb5182efdee0f29273ca449c93e0cf9b197a67a08ffe0edc4b4cad5c56b76ee555106307b643ea2b361cf40fdfedb29904cfd8d45ba632e9d609b05e7de4fdd5d1e59137fe7c7e34fedcb4f97ee7661843ad8d872e33559afc58c00e14e4ed2b4754c1c855873c066b135bcf548838617187256c08d5dee31bdfa663}
\pessHexLine{03adb31aeea41178adf3a0f506dcc040d3899c589be4d011a2927eca7e02df33d0ea0827add8f5adf02662498732f4552919cf92f6d73f025013b5388b6b20da222fe964679683cf398287bc3083b18d424d7d94d3fa7256cb9f521f8c7156befe96a0e53c766f0ee33ee79b3d83bc479acd61c09f8ec591c00f8985d539e610df8821f5ed4ae64b56326adb805d962cce0042f319e9384d3febafb4e5b05d91}
\pessHexLine{e2b071cfb11ce3befc4925dc8a0251401b17fd01435da4fa1b64b5f1d4f1825a35ca4039f0475db0d53de2eb758b5b4b68929d4ff6b8c9bf789ccf85a6e42aced0b91d13f73f58a3aa7a9837652acb6e3904756ff798e66b2c6b246315e9f266e603df5c96fa99183bb1b68a353ea5e38c0aeb6b4fe9208b07f9bee343ff949da7f7de3dc475e6ab76bb65ba6bbc0f9e4178b5061f60532a67f3e70d8436cdea}
\pessHexLine{beae95549f4dc3b3b410e8115dea633c755ed1c6c39b62e190dd0b24884a2051c0c67ee987e8d76c3eccd7b6733bc8e1d31041b7d03cbac2859db969eb872701bf541ab9725ab0ba49d1a77fec7870acbedaa60f0df780eac64b1e6f6c4be7869de5c8fb5c98afe850e0c6dd397ce3dfee39237b09d2fd564de63e31ec9dcaa551f7bc2c31dec1c03d3739329911a2215df11ad8af9616f253deb6c8d0377f4a}
\pessHexLine{9ba91a8e530dde4dbcca77915b87013a0fe122073506768d60eefba01b7750a53b80be860d46afcdfae7c826aa3c6ceb94bd3bfe2f464a6d5147e7dbc4cdbe51d4c2c87ebfe3c6bb519bc4e048f18a4f8913876c983d29fdd62b4c9f9478a38fb4f9332eaac67b028a71317bb1b65a3907b30e645f220650a3035ea091d6ebd64b7ca2bb5e5737b15bfabc7b0599d592ab3048ec773a164d95985e18b60fe41b}
\pessHexLine{18abeed75a76a65ac9f24c521dc0d577ffd273f1d0df2d98d05b3ea870421d96d03dba6bf7cb9df1834a77c41ffee329986839a76f66869a22cff3257f28d3ddfdcec4747d6863aecd7b5d5a5d5ba2714a47ef43a8076dc3298cc8fc875fd31ac69362e73f23f33d80eab619e70fa9e177eeca0bbcf07fb359f475b51b790eda6af4d3352749a99caf2d725e585d453537d0b860cbcdf9d28d21bc743a2c60fa}
\pessHexLine{de4ebbeca847c5d1ec3ee79951651b0cd928a4d73b6c4fc59e86e3bec65953cdcab4a8c171d529427d1b1c00c153db446056bca9c4195a5288d921aa8620fce4e4f6bbc7a394f3b9ac75f5a516884b281ce1eb26e07d07a229449dd3db790ad3c71b58a6c8979b2c5fa5b0bb458c77025bbe6e86ec067e38e0e44f10bc787c427cc74687ae1442f0a1b59042d11d5b54011ddd28458902e51897cb56f9858d66}
\pessHexLine{ae0d956c0874fbe4d83f346e82059d38c9464547c21bf3e0cfa1d7c9894a2d71772063f7830dd0a0dcd1796b03008bf1fc1007de9c673a392679b71f4fb092d509b030529ea717918a96f19321ce30677a947ccfe0cbecdc41e6894ad3755620429a69f03a9cc5a59d26bf6e1a4d69335391e3f76f3c6f7ecb85ea37bef9eed3d8cede8362072573270702edec7a91aac195479d94a6f3a1299c7a87e66f102c}
\pessHexLine{fbad6f1191badc11b1c1d857a72d0f673e6b491c26bc0e8ffe6eaa3cc19c8c7338fb6699ab53673cccd0851ababba0e95c709b640130037e19677257c4b3485b02e54b53e6c8fd644e60b04465705eeb6a814fc9c3b8aaf2d9c499c50e91e75189bce7c1664407346110e78e356bc3300b48be809f019648d2dc38a776ed3b6f3590aeb37e4cab00038efd9def7d0de7bd3d3b2974a07fa1873621117e4acb4d}
\pessHexLine{8a9390f95d0459174acbe4ff018bf067600ff619601de8b57583c299aeb343d65bf2099d88f0b38e5aa5e267d5e8d36a3d5fcdff6f504b03041400000008000000210041a886ee92060000eb14000023000000416e616c797369732f515241434d52657065617465645265636f766572792e6c65616ed5584b6fdb4610bef3574c73220b856902f46240055c2741022441e20762d4108815b912b7a696f4ee52}
\pessHexLine{0f27057a2882f65614e839971edabfe55fd299dda544499462bba70ab04ceececccef39b598949552a038792150b2d74fceef8f0e8f53193973c3b5582153a105d1476efad2ab33a3541f0e8e1577054229d16469412ca11989c8364464c3968ce549a435a5682eb18be2f4d0e99503c255a0d2c35803cc8108ceaa2002e0d93e38267a0f85868c3550f844c8b3a13726ce54e98be84828f0c0c177601452f20}
\pessHexLine{152aad8589e1e1a340b209d7154b39bc7d7672e2547eab78c514cf82b2e212ded54c9a7a7238a90a311229b37afb4547b9b6f482656cc2540627d69867739ed6edfd43d2f8c869e00e782f6456ce8e5855f1ec052ba65caf2d9db261814b4fb9d4fcb018974a987c72ca2ad418bf9423758779b1ed8d53915e72a3bd295b0191a54c311cb5a143d0ffd6d381e626292babf584cd5fa06c33e4cc6878fced37f4}
\pessHexLine{d92038e6e9535e61ac6837082a25a6cc70f277a9f8042a7756923299f2023e9cc3019c2e2afe135c3c17d2e0139c0f20ac618a1b675218a616701e4128f1fde6973fa300f0136a7c3b31243844369070f3e90f248be0c0ee63240a8a0e6ed7b19053ae348fc9369846481caef66b7cd511f45b2c535a82833ea6090a5333b8b8f9f4fb6a3f213903dcc919662947456a27bae3a83e99e105350c734396fcfa33}
\pessHexLine{3018b66dec4148abf31e6ecc917308f3c89ac5fac39610d408fda44ab8f9fc37eb25379fffa1a7a17bca3d893d296724df73bf121223f7ecaa16d398546828753dd458108de851619f30d78a05a96adfdc7973fbcce754786929c7ea508dd1bc95d589e39a47de6b7c100453860946d9f4e1cac50fe3fc86ffc051ded560b51bdab254629c93735e61f9da584398159029301e05acc36c12ac3815820ee51066}
\pessHexLine{39e10f845707fdab085a02bd0c94a639cfb42786f0c4be6d124648d9129f17489f1537bffd458471c1e5d8e4282a57b4ae70ddf2361b2bce8b37a5e493ca2c20a4e30eb34c71adf7a837088a326505c8d2380c79403c0fa0ff1ddc4ac016fb738570b6e4cfb0304b8cd3e224b7d6ef12b374f5963c6dd8d8c973084d524f684d7789b171710e0f1d9423820159116d49ae119c36049fe1d25dc506191fc1a854}
\pessHexLine{3344dc236745385d0285750702441fd333a4148b474262ca8cb937398a476581e784a35ac20c042964da9eb360d9a59400eb1b984530755a286e4be2de5a28a7c59d74202f5a055cdb43002800d354c8a0015f774283bd1d5ad9125ff7e09e0c6905c3e347b86ef7ed783781b2e006cee86d33cd1aa8dc9f16ceeacde440a6c4a19bc546842c34fe792d6d8f8b5fa1c4970ec57c28c999a4c3596c512df118d7}
\pessHexLine{f0372e1424051b908f1d84b36e9fc21d3329bc4bd029effa98b1ab2681b94320ef209bfca9ca9562168fdc8cb00f2d511aa520a3149c4118b2f8716fe9b0baca48d43c7e1c3f412d58fc24eacdf16bd5e7723c2f74021ce07ee9443cc7bb0ae06ed6df5639f292e5b0de687554ef2ed6f4449c5d71b6c45e76b1adc8e63189e6c5686b51647cd2c3630656642da9a6bbac6206be76130b36ccbc4769b9e4b26a}
\pessHexLine{5ce0eb96747e654f25322f7abd66d7aa30a0064e3317416d17e2c00c8748a4fa085214146d57271fa9cb6bf49fc0afbc890ee9e984104a2544d25bbe17eedd15474fe4833d58e4354e344e55bc038bc26b5cc1097804575456250ed107f09efe0d9ba2b2899d512495bd791c7396ed0487a18787eb25abc598d6a46828222f11633c62a48dfbc025f25c9373ee838e342685d7bdb98e7a64082562936a0ea57c}
\pessHexLine{d8b286393c6b86aaf6d19b52a26512bb090df9cf3c7ed66406ee6e1ab53ea186fef2032173d3c56ba62e81442fc75b4625bb056a5bb8d7a05c4bdb3bb6ce5d1e02acc49732e3736753eb802d16d181807a736ac55ac2cb84ed2c894e739ed538ac7d29695cf65eb78ddc8f8bbac11dafda8e76841b44ba747751961815a19b21386cf9785f73697905afdaad31a6becf185347fbc2b13aa01d98686f64567159}
\pessHexLine{41115a39e6922b56886bbaa2cf1a1cda42a20e2c5ac7a1a21b8744dea3fcdd0593fe9a423eefd16ee21c3df025a49b0ed8597cc1aacdf5372fb55b48b2bbce3a0a5e93ec34b700ddbaa792b425f13a3df5b5845a49ee4dda185a06cd9e2b837c0f2afbcef1ff40e54e90bcdf04ba2bddc36e808e6e03cfdde8ec2ec93be59ab27d5317f247fa1566ca5729b1a363249803bb9ac9178d489a2bbb9fb037d2672d}
\pessHexLine{d7d7fbf62dfd6bf32cf84f37846b20af7a3dd72f32775162b31662bd984c8280cb8cfeba7ef7fb17504b0304140000000800000021005d463e049c080000ab18000022000000416e616c797369732f515241434d53616d706c65645265636f766572792e6c65616eb558416f1cb715beefaf783d75d6598f6539350ad52aa0756d24a81d2b568a0031d4017786bb437466b8226724ad90430e41e0f6d602edad}
\pessHexLine{0850f4d002bdb7e7fc14fd927e8fe4ccceecae24db6961d8de5d928f8fdffbbef71ea9caa536351d55a2585965e3cf5f1f3d7df95aa6fa5c9ad548f9d1e3672727f1af6465e551b1d046d579f9425c8c460feeff849e6accb192ea5c52256a752e495ea6d25ab2a25c16d2d005e65329856d8cccc86d4026ec108fbe58af6b17e4d24852d6999497cad6aa5a74837a4e58a28d2c693fde8ff9cb6869e452c0f8}
\pessHexLine{fdb9486b6dfa735fc8b214f4b3f8211bac744d959419dc98631aecc3f1a5d133315385aa57235b8b5a96b2aa6d4cf71f8c2a514abb14a9f40838d74f9cedac8368a497b2229be2bf8ca66af16a298d8013d60f38d4a62a7ce8c347c7edc63860fa5457b5d1057dde88aa6ecadf540a1e9627bac026ded2b180e513c5bb9f84f31dab735d1fa50eed41e0e8a5ce9a4298a911559abb5855ba4a11aaa616b30250}
\pessHexLine{cbb456ba1a8dce8551ee97e8c292b674402fe00f5d7ffbe73145199de107f7f9cd67f22b69349d9d8e46623633f29c5e4babb246fe5aaee8e07044f4cc85fdb96e8c92269ee9cb93a6a468de5494c0ca7360803d3efa48db715cc86a01521cfe92f6c7584914196fec4ba916796d293a3b383c1b770bc623c4589d233894c93989792dcd4bcf288e164579862db2ebdffffdc206e3633a70965f2df9a0147d05}
\pessHexLine{480826afbffb1331fa513bf0a5aa2b06b0db8b3dfa1a5ca9243b3817aa6000f937ab4b49867f0dfc7d65d442413ae4c163bce08989cf45c1eab84f1c565535d28ba0653d615f2637d8da88a258add5116088214812338bb38dcade396dad975e17a2065197b5b3ab9b9a047fe27338e232486910e64e6ca25622074330024ae316bd3b90f2819fa92ae389adcd682b3e7d7810cb3a0838b89858dd54d9073aea}
\pessHexLine{e973090ed2967f14cd04dbfce15fc72283ea9d06631d82067135de58980ff722834d2e57ddf9a316c54180834fe3f8c2d1154e3231b08c0e690f98d06c85d54d35d745d6c521a08401b15c22e6108495756c9b329167c915c48521c559803425f89c0a2bb1ab0bf18092692eaa45972e5b27dce83dec0f1f7e81bc097251d914ceb2b3d7e3af3bdb6e33fe2c660c53d1dd2cdf0d81336f2ee8cd868110e86d33}
\pessHexLine{584808d5a473f8d4cbe799530b727bcdb99c791fbcfda9ede76d2a05d79b66c9d50a2a424c452ba591539ea8a9001f6baa2f34465030585b82c36f1121a0ae664d0db86b0d3b2ea3ce9b625da658549bac9dfd08d6b6f47af4e0f1c707d7dffed5c17dfdf68fc44bfcac899b014acc699f607e23bf02a95a2d0b95f2f9a35e2ef6e822d3b90257dd185f5980947be3b00b6f100e7e07e93b7ea705505729529d}
\pessHexLine{0f76583561a227c1d604c78fe5e512e56602c2d7aba5748cd70e9053accc052a7fa5fbd9e260edc9ad99c4517ea839228b0a496f36d74d5a7f423a3f0d3e0f369eb4ec9bf03f0952c624889407e0f6e92ef11692873aed1aa7b5d92af1f22d45c5a9e90323084b3ffcdb39aa6ac969a290f3dad974be02f1b2c7a15307c05af9f08cffd3f304405572e157475ba20c600f65e97669d9110d4914ec5132de72d0}
\pessHexLine{3892751e7a2d0fdd0a8b6fb48911ef516f1b970d76b48aacf942495f1383e2294307e3f4cc9a43de9022cddb82d995c7b680eed6efb4ed7ba29c3fee3d998e37b57c5335dc299e28facc397e52a2de3fbb94a9732ef6c7f85f354934a57c3a8ed10ea0cdeb95d970d42ed0bb8f9c73af77f664ffb71b0e84bd7720e2070a8dafd0bc302bcfefbbfd642db4cb7385e553f7d3febdf732b34ea28efd0ff6f73efe}
\pessHexLine{f9308f754d523f140ea42e61b8f4f3097f45d63390469d2c9a773a04f0625384f3e76a1c3f5c57fcb0ad2be145ea7c4c90a5d642bd173d7cf0683f38812c66caa472298427f20912e7d0cd1afe049dcd7a21008cf69c61ace54dc6e3b846e76f5bf50e2bd6000dd696938329ef92c23bf21ff5aa65882f4046d666e596de128f878f1e3ff625a96db8bb8ebfa3314e7b5ba7b866e8ee6ed093e54777848cd4f0}
\pessHexLine{00efd607621dbe58a4abda674d5f491c3a896b48ccb9b449e86240019715ae58ffefe5eb55382976f015e98af2abc0049f84876df7900eebd958efa703b190e6e7e156f3059a3297542d082e27fe722368ae2ed17c8190337ff79ee3505de2b5dc83f1a22e031b1c6ff7c5adbb83bef36dedcde9e65d6d7a7030b3fc2373d0b36f3b70400c4ee0e3cc8eb70987b1844da23db88172b38d0bf39a82a52c7d5e7b}
\pessHexLine{fb968db7e4e1ed063e606cd0c0b3fa6fa3989bd4320b8d56e3eef130d3bb26a8c2dd12b8ab1599f2177d1e48b9d99df15c95b79700e3db143e430c9f139e13a38362fffd9d755e7c8d2f434a044c5b74384bcd95010c713c9c18ed9869d17f8077711cb214458adf87ca5ec562e46f93fa26eeff57c1df16b3dd8a1fc465212b6944a1aef8150b8e6ec68955d545673a8cce10ed756ae03fd13a1f6eb21a06fc}
\pessHexLine{85cacbf5a822ac84267dfe0f8f0fe87a9745836512ad72a9aad044d93497595348f7b2861b233f4051a6a51db5af677c47fa5da52f48e224d2f45e323a9bfe71ad7f93724575708d72cec8ec43bb128a9e97e232e8cd07ca7273f5becd08f663435db4f77d33f168d8496c712072073a09609133b1ee2a0ac92f32f876fbe661e69c676ef7ff6d7792a7c264be3974f727f71597c56f6e6a19f9d6829ef1700b}
\pessHexLine{b4d070f015a935be746f7e7b4f069839d73fcd2404127a74ffa49b6036b7224bb590baca350e3e47889c43d77ff90f5a223e929ed5020e5c7fff8fe92487ae27f97452e849aeaebfff271b1e2097e4c2266de7e5ca89c312b21d3834768eba00b79e2f346ec930b7d9dd0ec23468d2fa2b8f8c6b9b76477b57a558df3007f5dc5f23b3fef52c9ffa1b4fbfbed7173aa9736532db7f7ad9ea5cf905e07235b9ad}
\pessHexLine{53dace3ca8ab7ca2ce9935209c1f4a793a9831e8360b06d9e723874ce16a4bbfee6d740770c1178300420b59d88151bdfec3df467738b29ed639309255c67f6f7969ff2f504b03041400000008000000210027d2cf770e0600003f0f00001f000000416e616c797369732f515241434d536563746f724275646765742e6c65616e9557cd6edb4610bef329a68702a4692b919ca441120748820406921a69dcda}
\pessHexLine{40034758912b71117297da5deaa769801e8ac2b9f5d2732e01da3e41ef7d143f496776498a92652735205b3bfffbcdeccc5814a5d2161e49962f8d30bdef5e3d7af2ed314facd2c7aad2090fc486c4332185e58f463c174cbe54f952aa42b03c086eec7d0547cc8a1907cde45b28352f99468292c0640a854aab9c6978cb97c0672caf3cab321ccad64cbe8482c9653061961ba736ad46c21a40499b716089ad}
\pessHexLine{580e9aa755c253f231168b1eecdd08242bb82959c2e1e5d3e3e3ee451e57e984db40955c4287fc74c193ca85d0213ec7e0aebaa133b0c6fc418ab1d245c752c5a4ad0a0fdd13a1934ad8402a99a8a2ac2c1be51c0cfa41d1c0703b54a5d32ad8e290336d479ce14defdcbe893f4180d7559a1760aa62887ae1dcc03d78218c858b5fff88e0dd148ff8ed3d84197d3bff05d8c5f9f9dcecb207d3082973d343d5}
\pessHexLine{8b0f9ff04bcee5c4663ba87200a36500202402e89ca3d9b9b019d27e0629723878080673eece899298045818101932900690314cf08c0c65c80a474b271ead789678281f8e2b090bc816070f33fcdb48c2eb6c7116797977561293fe9a2e46f10ec9e7ae3bf9a03d010b0bb949322caafcec3ea8824f5807a29249788765d141e87d1721ac178f114194c7b1f6208519894c1f0cde8479ed2ed6f59708317441}
\pessHexLine{220be3423afe8e7a46fcc411d3c1ce168d16dd9c5b9074ba2413d4201d12b7c92c0514514d07db216125565eba068a279d01b370885a78440d0712c687467b45a9919eb03c812160c0207df60fdd9df0c753076f6a3ae922b6a84a100fb59864166542a2e77668e76a58aaf9d0f07c8c31442b2b0f9c0dfcac59b1ce8a1aa392419b630b083595009e05f60861971d1b07f871d8819ec3eb8bdf7e27572c4d31}
\pessHexLine{d398fd8986fe7d483bc8c85509a47c0c73a55303a1f4e97669b8b523e381634a95f20de660c76bc8b81fdfdadf09db53f406f3fa0daade8e9c2e75a127ac5cd726e26355616b0a4925ee0f76bc0ff4d81af6beb1735d52475a577ba5b2df9a5919692b7cd521a90b380358d24d7c17e77fb6b4da67b7144fe834635a50031a8e48b0a9c3d38e35ef96148980c9fb1a613cc1286ad9a38eac0f754d76b0735ae3}
\pessHexLine{79da22794248d6ea2f3aeaae3748ea3504c2ba9d93b8dfa84c2ea91c3cdc809f945d21ad0c60042f10d7101313e2374a517cf74efb1d4343d8a3f82ea5eee68ea7eedf6c7c8eb6f85ccfd91697b5916bfcc5f5e94eedf0165ae00b1c6770f1f1af95a10995d3514c580e7657e491a3ec2307e9171fff0e82528b1922014d81144aaa61c24a03ef4690ac8d86917be909cd8415789eb83a27ae88da8b7a767b4c}
\pessHexLine{da7aa26e6c7545b3124ffffe03951cab3c5d59ba0f13f766d7b88da19689dbc21e7c3f57d8efe424e77b73a1398c7381f12739ce4237ec536eb92e70e01a2b12a0f6cf8d412936719b010dd59c175c5a7a269061cbf29b077aebc18f5c2b44d87269ea35c338a39a1bae6754eee812f78ab1a3d252922b9672ed968906559701ec1eeba30507c7b479d1af8fb8f3343deb4c19d81833239633899bc9bd762020}
\pessHexLine{baedd8f053e6fa51140a39e3da70579c2a6f66d3b58386928501879df5e615c2d34bf05216f04a11d456633e43140dd1608a05f6e153d3592495852f76dac2aeb115d78bdaca46dd896467e9b088946c5e9a29dc10a4d94dc865d386311d35b3a433cd3afcb9486df64ce0a281fdcbf9a32dc737cd7a8ed47577ea657d6bbb6a8634cd46b3929ecbb615b1e7fb5de3ab6ed4edc5a0f1e719575bb81c42fb585c}
\pessHexLine{0c5486944dacc4a14b9ef3885c35b24c48ea1594995db7e8621f206192335f92653443e37553d023448eea32755b05b901e7a6894d6361213c4d81c57d0222eed7805f05ed7ae06637c7ff0feac0572d8b4c7fa6b7602539a0e9062653f32f1ac3079b42e136a988e277f19e3917be2d53f9e10a420b11fdf10b5118ae9321240f3d8b6dc7b8884c4439ecf5234fab579c0d2dbf105d32b5b18239a1fec0d765}
\pessHexLine{b49d3d68df02f688217e061e3897b0e7cd2bda74f239a71dabdb05f6eba0a256b0fb08fcbb5fcfd6976f3d071ba2e135b2ff27739b1777b55d678e8a12af4a991bd4a4e70ecc00976cfa5cf53fe57f504b030414000000080000002100262149f82f070000fb12000022000000416e616c797369732f515241434d536563746f72457865637574696f6e2e6c65616ead58dd6e244715beefa738dc75dbb31ddb}
\pessHexLine{01453231c83b24cb2e9bcdb20e6c84e5b46aba6b662aaee96a5755cf4c2f7041b48a925c46445ca1dc20014f801077e14de64938a77ee6df8e17d06a35d55575cef9ceff298b49a3b485f39ac9ce0893fff2c579ff830b5e5aa57fc1bb446c1dbf2f6a61f9f9804bc1ea974a57e7a515aa4e92b71efc001ee399601266b80facae60cce4f0c135efa0d1bc619ad155182a0d76cc61a2aa56320d864d1ac9750e}
\pessHexLine{1fe1267ef0a4c68b530e9a4fb936622039d2ab916613306dd348c18d6350aa49d35a5e014ae8c18859da6a6beb444be490dcb40361fd660e8fad818f3f7c01a6e1a5188ad2a3192b591998093b065e5b568f2432a42b96a10910c348188b307278f016029b70d3b092c3f3f72e2ed66df5de9c97adb3846a780d9b56840fbcaa0f35abcbf153368397a2aed4accf9a8657cfc554d940d6b2dab6937334c80a61}
\pessHexLine{d8ec4bceeabed0658b2ac58b0477df1e7ae6da01f57c9da334ea38e15694cf833103c1f3956f925ad5deaa8cac6e78b952a92f993188492653a6853b4f25683885a7682158bcfe2683f4063fddeaf219ff0dd70a6eae123618a027e142b51a0d777ae6d08084c557dff8a58e575ed2e94c54e80be27c9388daa04b880a02bff4a53fcae8eae2dbbf0d3a68eb21fa10891de58f414df8882dbefd7b52f121aa20}
\pessHexLine{510974693a472601037270f4f31cc378022945a8249e6e45dc1dad6418e67b09458d267240567852a946641ef73df71c909dd37097c73e0fe6feee9a860940fa50d85ff33257c367ccae8b5b6ae63650623e6532cbadc2144d1235c18858390111278d1653ca114c1da5f904b73e451cefb7b57372feb8fe94dc3d25b73ac557761e740844d41659cda18331c74fc92dcc9c3783af00b31d891b6590ebd1bb33}
\pessHexLine{4f18bd33dbf24fbc3e4498e91429bc9a283b97bc1ed9f1a10e8b8cac3545bd50ff774f3e9979b3006e09f3d4e61673ca14148c789e376a86eb827eb4188d913742a830df2b9eb9f52d70b22c02327895a097aa1ee9733d8274d8d61e221a164e60f1f9d711ec2c83b39fd0d951968fb87d6a063fc3a5b78f633661e6fa8d991d675ed9c0a81c635142f5064a5105703132db8eb6fc780dc1d95d77bbcdbb8041}
\pessHexLine{452aaf09da08b85d4927019dff39bbf37ab77d9dc49151509cc1d602aa961d5c0616ee46e118f5c899d8200a7e831b85444752a414d9d51a0767e24764dfc0c05ff66cf84dbc5632830d63ee6a3c7efe0e2359024363bb30f2a75d3c8de70372069fb3d2ae9c77d14e723a4b5d75f76593573975bb67d8180ab1cc2009858f478c4556552116f33c8347d95288f6429c1d2e83d57a6b9eeb612a5dadf9c7d3dc}
\pessHexLine{0bf8bd796e20d9abaebe87ba7a4b5dc9874b6d93586e96dd7ab7183a209b3d2a94c75cb516a97c618c43802f78cb528889ed6f99cd8a9c6d14320cddb3588ec3c6b2b4611bc6307ce8cdd4479c82e6116c3d96177c6e97c54fe04acfe0f2fba0f6865a4d30264da139abae90aa5a8bf600b6e7c05d059641b7a2545aa355ddf65026ab5efbdb2768b58fba86ff1e2eb176585cc1932bdfa714ab7c51b920c890}
\pessHexLine{ae8c0bfffe13faeffb5b0d5e7b9265a1e5dc32e3e5ccfdfc8f7ec860ba8a09421e55fe7f69e082c999c4e39b9e51cd9d53804f31f6f2e31e45f0c738dbcdb1381dbb9ebf1e15581e7b7472b26a7de420e2d8bbdb324b4d0af72fa5068b5940be4408184830dfac7bb7b19b2bfd90e1b47dab3c15e22ce6d455e2024184f97b2bc3dec084bf420eaee12e5e7fe683410cbd9dce8e68700893ed3337a0bf60f5b5}
\pessHexLine{c9697a17b6c5ae99ae4dbd7496fb699c72dc3925dda5ad2acd8d21636dd3625bbff62d071d92019786c391571325926bd2179cc9dcdce0f3244d434ae425732a397f66a78bd77fce0ef71ce98cce3ecb167ff8d777ffa4b7cb033897125459b68da0918ae2d500d63b886f118213e072d3734f0c7a9e74f824d1533115f5c83f7bc6cc24fe71e26301a3cbbf6ca273d8b27010c1f5ea85e1c4217fb40096597a}
\pessHexLine{6ec4346942eddd2d9d6977af51724f5aa4114f9c27e7bdae9766d9193abcdba994cef56477daf0bed8c98ef5da1567096416b3addbc9b42cc654e15916380141111bfb9874bd9b78f1f91ff7608db8805a99b1baa59872dfdffd231472df307d2eb2908c415451d28343c62251bcc201da35b42b680d797973967b457525a27cb58b320bb250b4f6b2a9acdf2e7d47dc262c488f4e6f757791edcadf2c38e379}
\pessHexLine{6f3bcf96e96b7ab80c85a456f84d863c39082174787cf8c3b70fd2e557f6c9c941facec19e71fdf047feed83d9515bc724ddec97be00e421b1deb89b64b9e3dc57c6ba9476c2dc43dfc4c7e56e6f6ec69d7bbb5253be4b645cee7d406d752d7cf49e462d1dd5e2cbbf1c9f1c78db79332dcd078b2ffeeabc1e80c6fb2bfbbebd4118c9622caf46dd3b6c593830c500abee7f312d45293ff70f163704558511af}
\pessHexLine{eef051a4e93b37df762b275b7958a15c60bd6bfc1cfa08fab4c787a2e6f49e7fd4fb69416f77882fb560b07bb8d5d90f09fdfb32e1280dffdff1979aff00504b030414000000080000002100c29ba93b97080000d11900001c000000416e616c797369732f515241434d536563746f724b65792e6c65616ebd59dd6edcc615bedfa738b9284a5a142329280c28de02b6924241655b9182a488a012b3e4707762}
\pessHexLine{2e879a19ee4fecdc1505dacb02412f73d38bf639fa267a929e3333e492bb5cc9698cc88844ce9c39ff3fdf30625e4965e079c98ab5163afef2eaf9d9cb3359a68a1bfe352b44c60cff46aa6c248628af796aa4ba62e59bd1e8e3c38fe0153362c141d713cdcda1aee7c09430b33937220559829971304b79a8ed399833fd06149f0a6db88ae18534333c3bd723a638f0052b6a949ec1648d440baeb49814bca5}
\pessHexLine{874ac9a962731dc3352f90a14001accc9020abfd9be2a38aab5caa39b1e1f8c0ad0e8aebba302034fce9f5156e89d248bb91169c95b42db29a77543bfc7854b239d7154b395c7e7e7dddb5ff8f7c3d92152f61cb27b0d79b40bf9eb7aeb97496c097352b4d3d7f5e4e0b7e26545a0bd3aecdab42e42265645847daa5e2159a99c14b99d505532f142bd3d9055bc237a2cce4f28c5515cf2ec5429a51899ac879}
\pessHexLine{551b467ed4ce65238c54222bebaf395b9d73a6cc8433a3e1f8e4887e46a34a89052a0e19cf3bf17c5dc1db2594700af77ff9f107fcf315b125c3bc39315210c1fd5fff01ee7104f00ee26e4a5430fe3dfe761b8ab30c12fc876b712a4b6d60af74277bfe80f4c6a98e8e94e8ad3891992c39be9140f7e89631e81529878960eca65d087ac6cb2aecae58da70a32e6613665bb70092542a854edf523da81ed53e}
\pessHexLine{44ad00023eafcc1a89ab386595a931ea571c79667a7c84aa2c70e70fa2f40e7f21ccd73c856588ab5d2dab30a6c282c5b8f20f703ac60a4309982fbe6e305878c0bac27a053da0f2c2bef73c2366b865759313c350f6fd4fff9ec968a6ee7ffa0fb1c57610b32c4bf85df23d573211791ecf2bb076d8633386dde2bcafa2736da3a5dc51937e52a6b92635bc9ef4f3ae9b1dadc66ec76616ea9bad68279db172}
\pessHexLine{8a118ab5f89e8f8f801998c94f41638b839bae22d16b273d1a48ed3d1b76c166723493b75601cb5796c5bacb3c6a0e0cb3e9ed9e47e8e899ba7d30b92830faff48adddfcb09c303d1cc75f981d8f586f65ec37df6d8b199abec0d3b66f05052854fa023b335989997fe7ec0d47d4229622c329825a1771c1cba9991da8e62128629c2ef88ebf431bfc833bf7e764e35a3699e0b08182e706fb3a044bcf9c58be}
\pessHexLine{e1eb3399a10acbd331565601c1f12995dc49b87d5c89e9ecd1f30a023c8dc5accdc5e76897175960d562fbcb784cd636127644e088e27df65d6683dc6283d34143d06a47aedc6ca32b8ff6d843dcaef874bfbc3d2cb7ac727377c7128329d3e3bcc34ed6a63f09b0dd14de97edb94e830f2c4f77b8fb72f009f1c75cf51d3dd6163a200979b3a1df96eee142d078c12d87f0ec5d87931b58816bbcb1ccb1f9a1}
\pessHexLine{2277db6458b6d82933ee835f303ad4d136b42ebdaed37498e0e038b42cfdc04a4636eb3d16dae38d93411704ddbadfcd973026e88078aa473614e77043da8685b6ef90c0a987e143d8a13bea05dff971b574011f34f5248cbef31c44890cbae757f8f442ca02fefbcf66d8053b251f865eca496f283afb3fba99e079c47b16912d61151f475bd15bc527b191f87cebb428e4142158814ced9902eefffea37b54}
\pessHexLine{4ec0a30a397c21ca02ec280a7256681e2d91c52bc497432760d51e52b0b6878caa1f39b31e40225ad62a75f0f3adee74d01fe06d0dcb7666ac1aeb347a193b2968cff5fe6fffaad19fa8cc96978256951a95750e83f10e150168dc6f278a1dfe5856147eda4bf0998e538f4aa875107ca8e4129f13fa63530f02bc0d643cc5720dc1bad34ff34b041a3cfb8c979adba4c4d8e1ec7c76f2e79ae63b369dde206e}
\pessHexLine{346e026e754eacaa11899d4b8b5a644e4a152622fd06e66f2ef03a94d04585c3dbb2e7c4354c1a40f600386b6797f52b609f3588534e7b5035285dc96ef7ac09a6d03aa4f7471a908741c1432da81cee3ba56b37816f36a167661a50d623c521350e444ed64ec278cacd859e7c0647e4ad126957c031d7f1611dfe6657cb362d1c0ceb01208fb66ee99279085fcde8f2422ec06b0f0532c2ee90167526ca2922}
\pessHexLine{43a504d711b89b0ea244be62a9c198d3f5ae62781dfcadc6d42b729ac6f662d704d3f7d016a6dfbce2df226a85bbdb4e51744bbe1b34ea291e7bd8d6d76e58e0eaba976d6a58aebe89d0ebca43fba67f376d73c0bfbdbe18c2d84775bbca56312f040e8237b647a35fed93a23ca08268ddbc47e9f75499c82e2ccada8c0dbf7c45cbfd31e1770acbf8c2610367a0df5176e7aab3532c9a0eb1ac2475abe3674b}
\pessHexLine{a73bd4652e0b6ad856f34f41cef99435d477b9a0fab9c3c2b7f4b689142621989760d6e4e8889fd362827d026d255891461a3b123ae872bff4e4434bcf85d26431bab00b62c60b2c3cd2a0e3d4a4523c172b8a43a3060417bbfb78b4654ff1f5dcfbe8678c5c2e1a64d40f5e574ec3c77eea39a5a52ee6bd18c0b9a8f9f1569e6c143bde34fcbd35938c49aa5ac28da7e8ddb512075506d706eeea89ad1f8234}
\pessHexLine{8972976d88e3f0fd296f3b0aef8023a7b1eaaadcd0449dd112d91847e47fcbce5e7e579b5b18a109d6dcc4adb7695c65e86e74d878700c33db6f3b8880f95ce5095dd85d26a2fabd5b7a7b81696db6b5d9b906a14066bb0c8bd1f7d86b0dde80dae1ce36b9df8ca45f5201a13373a3220ddc809277337bc6165ff9c6e126cb22b2ad2df23d2dea80c0db0d2f3d670515357debc3549179fc4569f894abb8193d}
\pessHexLine{d735a51ef328c395fb83d454f2e8d2c60768e7a0cb37fbb6b184dbdf102611a1ccd81a4618c58241617862579c093ee33a25ba9d0609a1a2734b4c69771e5d8b69c933f282a3491002792f504fed7ccab8c12c88be7d2933323d299939c3628e96b73e17d507ce45db81de331515da55fcba39185067f3cdd49a1a3e9c9014aef7cdc748cfe4128e70f221b595f8b333547db80c6d02f178825236929dbd64a4}
\pessHexLine{11327cb1fe3572b34579eeab56f79ebc3b48dc17b0a74f066e5607bfeb035567f2f6a0b10c06a68afb9ed5a4ae7deb0c88a74f5a79c707c1d327ed87abe3f0e09371d2209d1132a5ff06ff3fc4ff00504b030414000000080000002100c7c58213c4060000e11000001d000000416e616c797369732f515241434d536563746f7252616e6b2e6c65616e95575b6fdc44147ef7af383c50d9eac6a5794c772ba5}
\pessHexLine{699190d2aa4d8a2a116dad597bbc1eea1d3b33e3bd94f2004215f08490ca1bea0b12f00f40bcf153f69770ce8c6fbb7152b15192f5cc9ccb7ce73b178b45592803c792e51b2d74f8ececf8e4f1f3c2b0fca9e22553cc88427a62e8943bc09317854af4f0912728bee4674cbed29e77e7e0233813f3cc1c642c4f41d12ac4c582432a9436213ccf3864780066c2409182c1675d542ae6a0f85c68c315689ef3d8}
\pessHexLine{68cfeee1b7428d80c9c49e557cc18414724e0a34a06f502a1e0b94d9d803851273810ec282e957211cdcf1245b705d32b4f0f4d1f9b973fadcaa25a7bda2e4129e554c9a6a71bc2873918ad822d22cf6406a975892f0e4d19ac7557ff9dc5ee444a8b8c2dbd58b273967b25e73c61e17499533f500d189b353b6821da861303cf042c8a4589db0b2e4c953b12c8c270b89c8969561b3dc014561b4164e72a635}
\pessHexLine{5e23f7964c09bbefe7a0e0084e1162d87ef72ef0bc84a7189a4a1a389ac0e14b15e65cce4d76fbf0655e7ff584d4069de428f8847fc15501be93406501896ddfff31db4025d3224f9cb27b50165a202584d96cdfffe979a5124b663805a7c0e841cc4af06718a02368ec6c7ff8adb18e5aa13501b8819ef9ad6b77add1d9c603c8d81299448f48c0b02c5651ce23faa7887e68610309f22221df3f19fb874774}
\pessHexLine{e900d0300aef3aac56704192ba8ae3e93d40b6ce99e735feae4462b20f788cb1e1eb0744c81e3e93ceed3daf8575bb5a7025e273869ce3ea8cbb2cd061ab0b2f0411fef80e7abca38628400b082081831e058dcabc58a11b5d10c71d86d634f0358b8d852a3711b2372a52444bf7d0eac216ecc0eb3bc71e8a05971a1916cd5075b273d320bc8b2204e3f6ed4f9dff4923320566206bb4ce2de1fc366cc6864d}
\pessHexLine{a4e950e8eeb6a10bc20512072f1a1a4c1c8b4e469ed6e1223653a6c357ba47f3afc15fe323952fd0963c2e751fa2633c8c0bb4b10e97c88936dca4037dba598db3b41e1fbed435e0a47a1d960ad34f990d6c7ff9eb8a25d25a1b2367a936363a73d8fef8ce7d45d2bffd193e15b20f305ef30d20337258c3e43e655d2f5f9d2f23c293025bc737e72942d9dc661d4044d958eb51b0a9f558e1cda83db8093a78}
\pessHexLine{6d8830ab489d0b4d180636a7c9ff1579ebf751426e4a7cb4df1ab0ea22d1c722c1028d99d22227475777a37a2f0c5b7b95b488f9983cfbf00483381e4df0ba220541988f3bc0a812498782bf7247ed910078aeb983d96de07fbb73d0090741af32e099e8c39c734869170c8cc464dd9603ace6d8b6ceab99d9943ce46b2c4671c6e49cc34d80f9c31c46c5965d001a1b358342a2ee8b8e9453a83435ce01b487}
\pessHexLine{1281d08ef86525960478256d7b091f882fa9d1601afb361c4d23e8aa9b23de7a282404461d46aa4cad865d50005b84e61aa9be1226b30b6f8082c288b37437b820c9915365892f0b43c4c7a236bf86b7a3365ad35625d6d061957536eccad8dbd525ea1a127657eb5d530413d1bb9c8b390a53bced4add8d9c885dd13886b83d8987b00ea397ae825f292a3539a851647b12d661ea16685c84429f22bdfa9d8f}
\pessHexLine{aa326e5ba9eee32abf8de211ecd37fdc0d07756371e5775745cde15e8dbac2587f80e0ade60811aba9dcff5083b9f1fee474dbc0a1460cab4fcbde533cf0995c7285d242364c26b1517bc68eafcd215da9e6948dbcad46770e0eec1c4b13a6eb04349dba4915019530a339952590081c4d0d463b55c5c24ea792395dc40d1a60ed80da4d1a0a697fd3a4716d5a59a4726ec032ad9f582d8e7edd537d31ee9733}
\pessHexLine{2c1a3c170bf0d34a4234b99f322c8241fb6854854fdbef7faf63213eee841b510b81fdd3b07c2f817be9ebd8c5ac974dcf61fb3de786692e68c69edea797bf24bd2812ac5b540b5077c6a6de75c9de64f915a1d6b35930f57a23f465d3dd2eea69f872dab1a1cc3676e476c12d7ba37bc6b40d3e4d7ac25409b103eb2acdfa98811c99b6f1f84218830b399bf17c648173ef46389372ad21cdd91cdfa1d62483}
\pessHexLine{6493059436139cb5228eab52f064874ead39fd01deecbfc6859da3fd71dfbf7a2e491439b773aac7bd002675a4fc33cef2505fe2dba3ef63edb3fd2e66344138b7021cf27e0d6e0f6c6165c5bd6f83ed37fffcfb77cb30aa05d7fb3d423dc2f063c45230f9b91469a116edeb5aa82a19d9323c782ea435c172f1da862f7a8d911ed5f7183c8fef4806bb8d21a6d5a5cfc7b9c3a7dc815bb79a61d6df4fcb71bf}
\pessHexLine{79d8a1247223084ef91388bad705aac4ff4bdbc41eee7a0ea1e5e488e47673479c7a03164e95e635b478493a69bb00da9fd643453d53f4df459f536ae8d01a8fa85fea91fd6eb30aeb809d46bb07cce9eea1489f38d4c824756b7c9fc54ad47be373b4c02ce332a1dfe157f8ff00504b030414000000080000002100a38771b33d0700003f1200001f000000416e616c797369732f515241434d536563746f72}
\pessHexLine{536f757263652e6c65616ebd584b6fe44410befb571407245b38de4d1097b0b3d2240481d84776b3b0d246c3a8c7ee19f7c6ee76daed194f1027105a8e2021b8ed8503fc02eef04ff24ba8eaf66b662789b8902819bbbbba9e5f3d7a445e286d602c59b62e45193d7b3e3e7e7cc663a3f449cde3ca08253defdede7bf022e520a4308265e28a27301392e93568262f80c9040cee4b66c49203d3c2a439372286}
\pessHexLine{9c192d6a28342f98e644e4cdab2c839465f3bd95d2099486190e55492cd7960bd7acac9038163aae8409516c9c5589900b488436ebbd8ccd78e691d0a42a321123833dcd4b9154788895bc8c60ef9e2759cecb82c51c4e4fcece86969da94ac7dc53059750c6f891c091583c2d5030ee966ee359c5a4a9f2718e12e624033dd12e9e5a7336968e33cee4b1d3b83b2b1719dfb5f652e90bab5a236a87d3878b5f}
\pessHexLine{f0353c564995317d84fe8ed3476c052f854cd4ea9815a8fea9582ae3787d4a31e263749060f24b29e64ae79dda2c4978d2c7552a19abbca80c9b651c4a9445ab96cd71c6ca12adcebc929ba92aac4a39ab3fe34c9b1967a684fd8feed3cf16c1731e7fc20b93c287b8ed2d110a96b99f81864378244a03d7dfff12786c36d37c09b1aaa481c3d1d0dce708a9c86de029cf2bb4581246101b4af31c48675572f8}
\pessHexLine{660c47708c5c5fac0bfe2d9ca3e9069f603ce99f8f26e0cf91640cd73ffc0c4701f80b7c3bb26fc7f8b6c4b7338bc07100871ee00fcf673c716b0bf0076f735806a3c13bb2ba7ef31bcc03589205b3351e8f3bbf01cc2bc96b0357f858c9b9ca92016b5c4b19a64a89e832e0cf482954007c3147a9b3d115592b91ff4fc03001e6289c8d666e71090c78860eb8df7c0423ab38ec26df62d99f0e5a2eadf2801f}
\pessHexLine{539b4090a22eeed0838f1f4229f202ced309d2d0e354afe0dc6a4e2bf482ee46184465954f313a392d2330b3356c6cc885063d27d76074b4821aa60d47e450490bbf88a23bb587279e977034244930b94bf06b8a954d5dc245d0a1e689ad3a849a32ea883bfc6090b7b1656b1601b20e3caf4595ab5dd3d20938dcc19a2a81a9123e64be818756b8938ae187e9e8211eebd4b55eb67117f235cae88cfe5cbea6}
\pessHexLine{ec5b6e33e923d37a6c0d29b70bcebf3b6d9bf2cb4a2c2d8768df61ba66b1a160448448df8662ac174e491f13109ef305e626d743e302183d0413ed474b96052837d804f50658aedf7c077538501eea1111fdfd17a8996102b1fcf68f3ac4f05fbffd93ec4aad62049ede852eee3025f74c068a6f1bd985a291e4e46cf15295c196c0911bfdfad85c08690c944411e7529929afd1e47282cd877a4b1a4c068e7d}
\pessHexLine{27fc9a53887832bde25a39dd5d4cd0ae79c616217a7ec1d138bb37b439ad1b93ef0cd6011db8720edfe4e7fc903a86a75a252e905d44cb54ad6e053ab11c35ac61ae1595d10604c48456d31a234ea644e53acf493236fe3d1863bbb68c6602ab3eaf632cefb64fa76291d222349d1dcb7f7911d941a1db122548bec070249e51ad5788b6b45a867674a8a46dff741c5602014443014e250c7186ceb6dd9c2a01}
\pessHexLine{ed817f75235ab17c1e2995c13fbf623f375ff118db4e9471b930e907ba794032da26b2432a9bbe9ff09860e237ce7970f075471b3a36919a231208440dcdfb039a20bc8a0e067584944c106ee8d04368c55ffff87b7700978745c31a35a85377961ccccaed3e65d3b8a66cf533b5a0f6e3a21e1a5df1e0965a4429b351f8c2a6b9522ab882bddf277ddd56af74b5ab65bbd0916032beeedbde466d77516c0bc5}
\pessHexLine{4d051c0f27b63150b6368aa6ab683fc47f0756395b796adb9ea8a70c468d4b2a473863c0f913fe0af103979376dc68bcf3b4ea678e17cab06c30d0451c8722f2f8054e5d195c06ee49e313c1c59e71e43c8968827d8273e66ea0fd17e256c3a474aabd3b41462f695cf65f5a0f5f7607b0cc9da50c471d2a302dfc5fe1b848aadf9a09aebde2187ae192aae3e40410431239eea6f946a9c8228f9c5168b5d02c}
\pessHexLine{77077ad5d072e48573a54343bf4e6784c48dcd759757fb3691427f23e77a1a2239b09d28320a4b56e8078d059aad6e8e266e3a88feef01b5babd56d824768c2e83370a924f61775ec4371cdb8d75bf5f87a8aa8dbbdbac9dd5db1371a6180ef6546ff0a18d4673596bfcb731a838ad5ae7df541c06ad5ebb74bbc2e4354d135a87f8814dc27528cacfe692974c760dbcce13ddb8675b587e1161a33fb90c05b5}
\pessHexLine{7e9984fcb2191f6de339b9acf0ae69d6d0b40c7b716cae983386b7d5d0a92315f48532e3734307985c83c253da430f86aeb720080657d3324688c4a9bb80da1eb3350af6d07117838c1b28c83b37c0be235244b433032cc9eea47245f0b1bd2f4764d75981c29945eeee13b64c61850c9ae97f7857f137ee81f6bc2bc136ddf11062966ed17dc66ec2a5e5b9011b7bb6450d655d5f282c60dc3c84ccfb5bc14e}
\pessHexLine{1ddc970293b69bd015aeef601b7adc6c47adf41161a0b5fd263a0c83cd9f1d26d3b833ba256506d337594384084fad312c6e521cb4c506d76eb62c4215dea5777887c2a1bb99bb6c22f1c7a1cbf261876eb28c427147f56b98dcd5dddfe9aa5c26f477d35728ff02504b030414000000080000002100cd63782c640600007b10000028000000416e616c797369732f515241434d5369676e6564507265666978}
\pessHexLine{457865637574696f6e2e6c65616ecd574b6fdb4610bef3574c732223998ed4f4e2c4056c274d0b38896b072810432556e44a5a84dca5774959421a202882c0b9b505722cd24380b640efbde7a7e897746677a9872525c8ad162c919cd7b7f3a6284aa52b38902c9f1a61e2ef4f0f8e1e3e54599d337da464a5559e731d04bb3b5fc099184a9eede4c254c0913485520959c14069a8461c5255cb8a67503871bc}
\pessHexLine{6fe463f8ae32605851923294e17ac0520ec28090199fa0507f6a75b0b4aa590ea5e625d3f8182f066212c33d9eaa4cc821685ed55aa2b2ba6f78650235b0724a8ba1c043a0beb2ae48ab48b901263348474c0ff1dab2955cb34a2854e00533524c08777603c90a6e4a027672ffecccf9c21dfac4c2b83fe1694dd201ea9170943363448a46bf9df6b5c8e664b092f3dbc33a1bf20abc571f7ba40f997966e084}
\pessHexLine{21224f715aef7169f8a1f01707f9108f568d8a6376d96838d44ca6237af08d90a2e2077d9e0b264f543e95aa102c0fa492a92ad011ac9f73303cb5a0d15f892a2dc0824dbee54c577dce30309daf6ed15f108c99165624bc803d98bd7a1bc1f923fe946b05173d08193e3ca6e8cf5ebd8f201c95787f71b7fb238b732e87d5280a7245ee90aab24e861bc5ece7973760ff6b1fc763cb06176b7c146fcb172e27}
\pessHexLine{a0f37aec93012e80c5e8c8752b79632524d628eec49d351ebdc6d30d3013d3bcce38e049840c301d94e6058c583ec67cd90b00ff42521ef903b642bd74b74fa783d9d59fab4cb337ef57d81c87bec6b1a2b6433cd61cb933fc88cdc86afb040feaefdebcb09cb3ab9793d9d51531b75ac4d49edcc5d8ee63bda1bd1cd3f2d2d0eda5d299693cec290511ae050ed03b630ef789f4915825a6e4e93c60180e2f27}
\pessHexLine{31632ecddc7f73cb8977d50280653f25066c0375cab3c421710c10bab48c4b85a8230c602392f341854642b452b16798c9c56e375a446cb7eb0e0f4614259ccbf62356c599182380c4f07cd06bf460958e1a459956e575453b6baa7a0b08722b82d6367d5e97be84733a42dbdaefdd0155f0216b341ffa822b7c16143ed24d3cc1cacf5eff2251924fb099c2ecdd5fa77137eeb4e91b7f67effe0e1cdb7d028c}
\pessHexLine{cd510ef967836dd275b31ce5f74649570a1b495e660388ebc5f13950a3b9ec674bae17d18a78abb5224665e5fd8af2ed4508dbd430ad5cc24aecef594242e4fa797cf4206f63e86da417178718b3c3b8ebe3d6a5b805acdfd77c0ccd08a1b85f9b2aa7b58c9beb13263434bd3908323ef0d30e9e53d137adfced0bbc7eece642f883a82437068b145df7fa3758ccb4b061995b675184c7f8099bace4d459e7bc}
\pessHexLine{31ab54818db6d69ca614d17190f4e079da4cccc7a5d9dbefbcb0e206cf0be1a43d8d50898d15359f311d6e4383a9250ee867b68be36dd2c79d031bd75a3bc09e0393788c28a7f46dd56ec3175a04e3b8136d4239c618e0d2c104ae01a7e83eec56f6e18be5719969d46327e636af3dc563203474990d84513863f088bed5cef71dd7714bff7844f77e1c616b746d8e087d954d8926064043e8ee6dda65fcde71}
\pessHexLine{56b03cf74e8b752d9ba64a538ee786bbc2ddbce8c50e57038726e9f24d17758d5c3ed2677edd01724014f771ef4267b8247380294542821b3b2742d8bd49905bb7b1d4483596c406afcf8d6e70fe8286316886b6aa2b5afcc2dc05e2ea253cc0925d39e6192ae7c74a957161cbf8a333b4d58da08359d476eeb2017e10c5ceccbe55fb04978bfca0aa785156b15f6e81540269c2f33f88680e38973a6f783f2d}
\pessHexLine{6bf1e016c9e94346dc4d5fa7b662d5b4176cde7789d3b54470fe6a9e6fb5412da83f4d526630b90ce50c8275c984940fffbab1a6643e85735c32137e91d8d96a597bdb58dcd8b43c4b90282f3601ba9e789e0792a50f06b4676350cb81ca33986fc447b8e12a239c336a33b24cd86311cdeaeafc0477ec18d5103e3548f8047793ca720b320f833bcb07595bbb1d7a27d55ea716acf4c4de12027cf719ea033d}
\pessHexLine{84e40e0c6ac92715284b76fe567089f2f6c1a27f36b3f8937d34693228768661b08f66ec4c5f11f5ee9cef02a4c8638538f6d66df39b4c9bde0ba0fab64e7130614fc6b1435938997a62b6e42957e73d4fd96abebd6476ce3cc817a56bec2b5662df2bff77f5ebc4bb7bb357bf47bb5fe252b09e01a64e539a99db2b7dbe85d026316d7ff8279c4c71157bf307fe74dd5234bbfa55e081e9793b74fd5aec3543}
\pessHexLine{637f41edae5369e478bf6e87105f725b9aa18f77b47f6ba5bd78a04b924de5b9dcd9dc479643e70754804d89fe3ff90efd1f504b0304140000000800000021004bb6aa862a090000c619000023000000416e616c797369732f515241434d5369676e6564507265666978576f726b2e6c65616ea559db6e1cc7117ddfafa818083cc35d8db84b1a3048538148c92660d9e22d9460811cf4eef470da9c1ba767b8}
\pessHexLine{6464038221044cde12208f8181c040922fc87b3e65bf24557d99cb5e484ba144edf67475755d4e9dae1e8924cf8a129ea62cbe95427a87474ff7be391617290f0e0a1e8a9be7377c5295224b7bbdc78f7e032fab528a8043197190559ec78207205992c7bc1800bfe6c52dc8925d70c8422da47441920555cc8a9ecc6294012161925569c983018874125781482f40941242918a9243c8e278cc2697c0d200b2}
\pessHexLine{425c08b4f09148037e035955e655e9c1a3c7bd94255ce66cc2e1e0f9f1f1a2f5afb2e2b297e53c85fddb712182da1b50a2f570b70a2e7809f778af94ecc54c4a3161311cb09c17df68a7c07cee162c9d442fd814be544e3c1df358b0f4208b6fd32c112ceea5593ac912349e8d630c0d9f28d592977e962bab1276b3cf59518e39c3580c3f5ba79f3981233e79c6f332820d9ceef5021e824c305c5f720e4e02}
\pessHexLine{5b307bff3717b676e0b33565e52b8c5a3635367a796d0d24fdcfd792fe46bf07b044704cd948fa497fc95cc1275911e0340c9bfdf7584ebbceeefe22d0080c016c0e6ac384778dfe936c806b03be60ec68cd714668cee72efe3374fb38a6cff3515f6f91173c67055fe2248af5376a71255c20b4448292a59684d91fffaa5774d6b674267db5fba6db77ac337d8506e3f25e9696451623cabd322b597c42ea4b}
\pessHexLine{5cd6b893b86aefab4a45ce19dfbbf5439b68508f21e9f5b08ab28227d0644ec2db12e6f4ff084e44deee6259055870256e188d5b0fc66e6be0d808a1d8ecee9fcd7363fd581939be4568c45817a734ba668520dcfa6312c699885d73d86b6b0dab14fc9d27d639a564f6f3bfec78b03e18233d88249ffdfc6fa3fa84649c155168bb8cde4563d71b9a75bb1fb86e640d3e6819dc0200b94b4ffd2cfc2d82ead4}
\pessHexLine{80ea5483caac7dd65adb24beb354e3f894707c6a707c6a710cc06fd8a4a490340b0efa4a9e90b7d73fe93f7307cddc5e7f9722d5cb0b71cd4ac5ba0a0a225524ec84b6d05a28ab8b8ff21d8298fde9172c49f87e10c2f7682a1a81b3c8289e44cac56ce25f5925a86b6b27744d0a2989dfb2d2fb032f3214001f27ccaa84277e958a6b10ee825986bb1ba03b12bf255f28536a2a48d0a21661a041b53bb8b730}
\pessHexLine{f0a949c3a5702503a90261318840b57bbcf9967f8766c2d519380c1fbe101223fcfe17c23fea87ab2f46e7cc8b797a51466e2fce88bd532c6145a79f24b39fde7d023b4f080ac8f72f94185c2dc81d2b21c7b9da9abdffbb7bee38c3a1faf67873dd5dd44ab8d20bda00d5478a67400757c03c3c741657c7d626874411f208fa7999624166b408939cdd8293d6ac83df95cd18ff74edb82e7085ec2ce52430b4}
\pessHexLine{026afa88b3d8c319c24891675324b55b0d611fcf737fc230d23afa587112ae5c25906645e2a715d221a85a67a83cbe85374915fba8ec0c2a421ed010f5aaa7a18f2763ca2ff041582a5b1c821f6d606620751b265400f143511a80612c14c670434237b1af3ec949ae3eb3105c26e41021353935d12b9fd78eddce31d684669f864bf4719955c584cb9656bbe46b5a62aa81ac0369670ed1de95872d4a766b43}
\pessHexLine{c5b34ac32c0eeafad9862ce117ec57ead105f7d33bd72bb13b91f0b535e48802c76eb05871f6de339eec1f62bcb05920d10d77a17ee17e3bffcf6d56ba406cfc608f43ba3edef48f54bfd2642c22757e50ad8db6a82ccf4db646e71b9470823d0a5165d00736be787e918978dc2047ea0a53d6b956a7242a54a52aafb095779cb666f5cd16f5a682542d4a9b883074bd242fd499d4d4ee60b1d01d19110374ad}
\pessHexLine{de3c1f416d903ed4195e0af049e8e7ac8cb691dbf15006618d9d5854cf69a75c3a1f186deb56dd6e98683bc47b577535d781baa4bd57d38ec38280a6f4073ec0c01220e799c879d848d76db5473bb0ef0d550488ff91db30d4bff307cebe37c24314995b5b7d38581216c74a8d8cd491e271e7617ef32a49b7305c5af092e1b6c191aeb407a2e677d2b8a727b7cd10a3a3857d98a04c5ec948dbc94a8ceeeccf}
\pessHexLine{ffd886182f6a85c0335493fee55943dbba6352bcfd762a9ba39a7ad71b1cbed4571ce79528532e254ca5ebd67d7497deb52af2177d851b62f35623ae71af397d5c93f94a60a207c8e2373045b371f80356016669e789da4f6531421b8618b3ee1e5ab3258f7aceb047b37aba02f3914ae5b053a2dd1d1672a394d64de474d069d29601a82d3017228da4f50fd95e43e30790e821e43644d48e478972527751fa}
\pessHexLine{8680ebbacd01a172d884657fa183370d5295e2e5e7d297399f90de1c4b04fb40fc1ca97e50b5f2edf25ae2f6bef26da5eee56a3f2a077b7339d89beb5383824d5b37b5e6058463e1fe1d5a88e121ac2fdcea5a4d0fb53c845cb484bc9bddbd83af6677771d278fb149e42fb22cf71276c9892762e581ee7efb4ed11ae1d5c4457ef38683765d91b55f513995dd32c232d4c4d62943f536c75621ada595f5d572}
\pessHexLine{4e83bd5a5af0b5ee978734eacc776e791f7625a7c361810c0cc4d78e2d318f09945bb08ef9de35851c50b76a786bf76c1b0f6b294a712dcaba154478af02ade9ea356a6d6bdfdc3aa70a90ba57af81e6b45f4034b15a8169b5f9a292391dcbe04a91bcd42f59547436cdb3889e450c73284d12cd84f25284a6b3a6fb440a0f9d38c063c97547b5ea9d86420b21120888b836c2da337feaef430d246c65b14dea}
\pessHexLine{127d7daa3e57775c040b47841cd650824e0af9997a24f35894eadb7fff832730bd31f4856ac8e9471f0a499666e034d70a8368e91a295c690497750fba49f355ce1accd8b5b0bc91b2906e9dc41f896e687784c65a4d4fc44ca6a1d1367a9e0d840ae3ebfa66b322592a18bf2e6140dc15a961641e37c2c33a16badf6e5f0b236f68af84fbd683620a6f26597a513c2d2e56c2a915163c5b90c71e5c615eaa29}
\pessHexLine{e933ea595e9bfd54348a2c2beb80ccbd19d668c4142ba4bca646a8086393ca875ee1e956f910c2224bda39514da6e7b90d52d41b10f6e9ce9356ab64b0c83e8543771e622b20d702b572ca37f69ae9059eb36d9c994fe77a3842bbed7de79be1e6559f8ec5ba7a77d0b5eacc966d2caef9ca08eb36154b5b31f3a525b04b4b601167746dfabd6a6b51c9db897d19ff32975b3b961607f3ed6e3df3a335e364a5}
\pessHexLine{0d24c931d1ca50751fb07ecfc59d6c74b549531d14db016092a6bd4e0a4edaf16fc7de1c9483cb41270bdb506031f869885f704d0f0da2dffbfe87e37f504b0304140000000800000021004642ce8457070000bc1200001f000000416e616c797369732f515241434d536d616c6c4d6f64756c61722e6c65616ead584b8fe3c611bef357546ee48acb8d667d3034d604bb1b0763601fceae01031ec8448b6c89}
\pessHexLine{9d21d99c26a90712033e2c8c716e791839050e02034980dc7377fe897e49be7e90a2349a091004c2602876755575d5f755554b1495540d5d8aba914a242c8f3e17652ad76f94588a92e59eb0029f7efcee5d74b99d2b91bec8595d6bd18f373c691b21cb4e68a0e5954cdb9ca94ecddbb6f4bc278f7f42cf682edb32e5e9e34af185d8d082e5f99c25d7242bae58c36b9225351927e9b69228abb62156a694c8}
\pessHexLine{4a4000ab5eb396547056b78aa754b0fa1aafe5704f2a125e47f4193425b0d870452b518ba626ce928c5208363095f0881e3ff14a56f0ba6209b707fde5db672f5ebd2be09a3b8707ef4aaae100cc3d17cb37c659a96abbf0735ed6fcb9700fcff2251c69b2e2255b938d591f2aeaa3f7424a95c2597de44f19f43953f6cb678aa55c2e165e091f658108b079cea9e68909b8b1daabf2bc1553c208fcbaa09226}
\pessHexLine{b47bffdd57e467051e8bddb73f9481e7a57c8103b092fc0ddebe42c8a808f0f4124923ff17701e5f77dffc9e902bf2f76fcb20f0887e4357339a5ed0eefbbf5fcdc2ab48fbc4149fedbeff8759159389a821802f44396fa8a1c9d4dadb90a8cd6bb1a04db4d2d9998e75124bad8d17739e7e02446c08ee424da3455a1e468ab37432e92ce1698da0722dd02864ca5a26e279cdb5a27bf70de43d58958a17c6b1}
\pessHexLine{b8ae7872180d3f3f0a0802648cf8e62470704379600d4dfd3c5a885c03cb5f2064627a91f244a41c2abb5306411015ac22ffe09408f3eddf4ea84d64dd20594f1fe551cecb65938dc63a88f32d6401e8d6a49e725a035b26e8a5c8754ef886258d0e815ae4e16bd660770c72e534eeb293c8b22681ad22eb72a45f350a3aa532df7ffc170cc509ab01c70c51d867eaa3f30baac170bad2de865928b2683ceb36}
\pessHexLine{656cc5f58629744767e62ded356df17752972cf3ad53089970f7cd1f40e436e19f343cd409701188b59b33bdcd69266acb85cc538d521330620dccef7efbd763dd27b5902cf892593280ccdb633218ec23f535dfa31f67f32ca6455aeb831acd0b51be65e59253e11d03dee413b26ea12dc54dcba1dc21347a0da2577d6689d41a91c8e4ba1398fad8dc61eb7e689d44d642c9c2c2cac2bbf325e85266c1e21b}
\pessHexLine{8247a5f624de1f25e8acc627b547a2fc952e402b0e55c0db8075f690c05b689c379bb5ebf1f4c2d64a40d712380846a35394d4e93841c909f92651fa201df35c75b78703970e441c8b3e78540ce863507ad96568101aff2899bad61d520318e79b8656963599115bed6e6f07dcbda3c4398a72fa478afb1c5f7639b06c72a708eb760eb8cdbc233a5d3a36dd03e9cedacc1060e89c7fc79d07d341a3113d7c16}
\pessHexLine{93abc0194668e387fc62155a537ac061580f4fba3ef4ba183dec844babb53d60b16c1b3447cddb09bda94c85f42d76e8df7fea51d4f7b54ee490e35af488f5b6e9a1fb72d7f6f4e389c657c3172036dc06c3ee97eb0cf6a0ec5fabe16b4b7e68b62a72c72465ff0721ed5b18164d124623e5b271401d1b03479ed54381e8fbd93e6cf064d5116bb547ca663bbdf08744db46e3f0f0fb5930e864c70a5dbe3e04}
\pessHexLine{0d9ff634b44d6135e8602ebe072d6cbeed4031d6193fb7e93e08f866db455bce1b26cc24811c4046dbda6c07a50e2b506829d73b19fafb7263cbc6f8e8d55657ccb02bd103720d4a8dcb49ff6a7bc495d1b847acad0077893273ab7bdedff1ececdcae5edf5d85c1aee59e6c8bd783d8ed6744ffc64e88015dbde65f7025e966463ec34b837d4396ddfb1f300e65685374f3d1d997182065818179b041945ea5}
\pessHexLine{c40af32bf5259c69f931e47d3bddbf3447a59ba047807373b8ec7599d2a30bf010e74d5ca11bfa489bf13e308fb603ba415669be231a66563ebcb144d0ad5993e22437c4683cdc8df8c1c71bd4934a4920b9e6e9317c9debb1b9a7d4e4db134795acf539b20ab8809a0f1f1d9e70f43418b632a5d0273bae9d4d76efff1c3c790a30d46da2ad92af0fa0bdd3faaced9e4abbdbaf81e0907efca7af49b7fbf62f}
\pessHexLine{9a6bb6cfed6e7f27d07b0c19913131f902b7067d9ee97ee5ec7045a7b31b9e4e988dd65c2c33d43dc7ab60fad33e59ba64594cfef79838f1056ae1b66bdf7750d015a2e305838f7db5392a36b6d638035c8bfeaf69ef26011c5d0f1677a331edef6e2f507b25ee8bba51566d9d11eff2b4381adda025ecef777b5cc556dc12dcc1fe5eeddd48be54343ed7339f1939cebb696d58e0335d5dc70733cda970e0ee}
\pessHexLine{1acfdb74c971e3ed4e796f50f4316023bcd7bfd80177e60dca2a2614a4e9a13d95f95920761fcc3f6e0aa16ca3ab7eb639ec638ad7b2553ae793be651693e92158bc3b40fe5caaebe71a99a8ce8350b8fb34509a6f4b542fcccd8561e2237f3c7acb11a3fa06def9675fead7df612ef54db7b25ff69d6d68ea9dfe8dc0d93a616aae7f5fd0f7c882618829462744501870ef8714d93202834130b8e635a8aec5}
\pessHexLine{ff39bb085f69eec8a760baeea317f79f9fc536512bcc0043ecc51a7b67416802734a99fd0d251ea4fc4c7f6cefd63d98b99151d77a4c034daca7aa54acf4ff19b5b528976ed3d8f3d01ff5df7dbfc9fc07504b030414000000080000002100c31c04e60f050000c40c00001f000000416e616c797369732f515241434d546f74616c417474656d70742e6c65616ead564b6fdc3610beeb574c6fda26911f4981}
\pessHexLine{d6b50fbb4e8214cdc3af22400257e04aa3155b8ad492d43e6e459083fb037aecad402fbdf79e9fb2bfa443525acb9bb5db20759c35971ccee39b6f38c3ab5a690b43c9c4d270939c9e0d8f5f9c68ac99c6fc84e539e6e7acaa05ea88df257a86999aa15e6e977ac6447181c63e5960d658aee476b1172a6f04d3678d5cab8b761e7c014f1b211e086e2c306bb1aaad8139b7a56a684302973f6166f98cdb25d4}
\pessHexLine{5a55dc6002432160ae746e4063867c86514ef7b9cc2c8cb9647a0992556812b828110c2dc1b2b140a8f8c2361aefc38c099e33e72bd9c8c120d35989a4ae91d1bc445ba206fa809f716940157e5d32312311c263ed1482d220954de0c14ee44dd62c433879727e1e62be50968961082b52354a3019fdc961c427af6ad4cc2a6dc2c169c3a46daa1f242f94aece1519d3f018a5c1119761311413a5099aea399b}
\pessHexLine{6fec5cb01aa14578a499cc4a2773c267ca0eb30c4d67a49f5578cd65aee6c7ac268fbce88d9d0b0799b9b1f5cc4310549d90451d0ec37617c19008c50b9e797823a964a6aaba0909300e36daf51a8e053386e44464d0a6aaf6e9a8d882e8f1186b5bc2c3af767737ce9e51a6ec181991648f4ee9278a664c73af3d16a0e1009e3b2eaddeff3680784a5ffdeaed4b7c835ac1f4328ad878ac714624cbc9c6c111}
\pessHexLine{8844a09cd8f29e6e17518e056896f3c6406c6e682471d34aedeced46b5e63366d1f14369acdca5d439b271a9536660f5eb1f6b054ed94b66939ccfe8526a5014902491b76e4259423cea22208594d1f85580227e43c986e9c0791401f002481d4cbdfefd1fe3101bc13170ae499200a87dbd0fe544e079a77d7a70341d3839885b17c560bdd461e9024a6f2c4b1891461406a1a672727e519a3178ce0a8b3a18}
\pessHexLine{b8ddfbd7dc4a222565ecde3d3de845a191e54b928e5757bfc0627575e504ee2f0ec9cbd5d59f303dbc25b8f89627260940e63ec669509fecb57ff729512d12e178341824f4ee105bbbf8daeb9dba6d5075f86caa8aa28e153d48529cde40a58f567b118e7c449f61d9116bbc242d8d2c94c8fb46be0543d5e9c2fbf037e082d18bf92fc8a50110c74c7f4917a24d7478d63e35c92e655e6c7bef4832d5488bf9}
\pessHexLine{ab60d58744216ec1a90f7070e523705b0fdb0b47db4d9bc4bacfd65460d367807f8d7e80375372a2877ab27af7eed36277d16c097fbd7d03014337f35ef0f1c255d14606426c6396d3d187bf42fff76d24a12632a1c629a8ed342179fe061989379b4aa22980c5d2c519f46da03c48e6c82725f1c2286abc240947b0bb0645cfe1ed75ba2ed7306d6b7f498b576a9ada0f14a9ffb799be10fb1de94baf25b627}
\pessHexLine{917e092f02a60768e3db663a0ec0224d1c07f0c8bfafbdf787c074fb5d07f1c75d17a1d3f274fba3dcba799dadd22d77e1d0156f2c147d79b270e64fb42ab8c004fd3788c3ee53d5684ef0548db09cca3973c3515c85447d8fcbdebb4e6972d647adc59293ea5170e8cbffcdc49a0afbdf3cda7d78b07afffb60676fff6bdf9e43c70b607ecc953b68315ea619333456d0b0454e3f6da41f1d92efd6b3574cd3}
\pessHexLine{19696a5bc36d022d2be8e5a21146d0054c2d71d93822adc7a7631a5194e1fe7e9779473e6aca54bfb9a35d40d0f9d956fcfd9c5b578dc4a1c242797ae905029b7bbdb69dfed20e834f6db6d7b25e3ff4cf081a6a66ee731f1c431d1b897323203e118b4ade7fe7e3318dc5545ba96c2ad7616f4bd6decea341e221ea0c6e161c35fbeb0938a492beb797fe0baa05d7c657335542843277ff6f9b9aff01504b03}
\pessHexLine{0414000000080000002100768d58a570070000a714000023000000416e616c797369732f515241434d546f74616c5072657061726174696f6e2e6c65616eb5584b8fe4b611beeb57544e9676657966825cd61e03bde3592440bc1eefec8c171e7404b6c4eee62e45a929aa1fe3cd21866118be380960e41418c825c931a720c8cdb9e747f42f4915a9676fcf23d804f368b1582cd6e3e3c7528bacc8b5819162}
\pessHexLine{72538a32faf4d9e8e4e333cd0ba679fa114ff294ebd2f3de7bf727504bc1cc39b0c4544cc22ad729683e13a5e11a267c9ae33c33866785116a06493ee79a2b035cb3b2d23cf29ee3e2d230c34194a0729d3129ae790a7cc9158829a4684aa8c458d325ccd9d26d58b28ce3484ea1acb208de7dcf5328290b9670383b3d3f778e3fcf0d93ce4f6644aebc929b382fe81132b67ec6938f7861e6f0d39f1d1c7879}
\pessHexLine{815b96097ea4f058cc3e29d0499363b476e2d38a295365a3ac90622a126bae11f6766844279233752274520903670c6d7d26549aaf70cb7cc9f5c619ed4d5c62e029e621ed0bcf39d3c97c8f99e72279c54dd9179dba94d6def6cbe6a95c25795654864d24a68e27361756f144b2b2c470a4e72d991656e18b0bb884113c82e79b82ff1aae9e0865f0092ec6ddf3253e3fcd1515766307cdc4a83f311af7ac4e}
\pessHexLine{608136b75f7d8f269ff2cfb9ce61d19bf719ce5ec0f6ebdfc3e71fe7292c02f013145d0e454ab66a8f85b9e4094c48aa5bcd56ea7932c7c040280498425cf8caed1fe047e3ae5fab2b141e7bd0c8a37c7abaa8c4127c14807ff42b1504b0fde12f4e1b67511cd60393d3605a2988e1f843d05339186c7ff8abe7a57c0a5cd1e971de7ffb7dedadff38cf25fceb0f6d80f8d84480eebc864860c46bb2e5fb5326}
\pessHexLine{4b1e3258072109834641370a46573c4cecbca6792fcf1037f72b605b124c9887470c8f6e56fb1c0bf592408367cf9f53fe9f54ca6228fa453ba1249661ae6f98d4985ef416f64dfa7562186019a4d33d86c906f5353a8b3ef9ebd76bb4be79bd09600e1fbcff2194222b20577203576e7578a6f334ca5e61365e9e2e42ca6a64d315f3456cd36245f444129749eb91d3622a0ded243d9c23a560da6b5b6ea4dd}
\pessHexLine{688c74863e6cbffd132efef1efc0d7487d80499947470389b612afd06249ec460060c41da6c2507d3a61ee7c05379687b0faa543a5ff8c3319950b6466df6f209a3024db8b47dbaffe183c1cc82e03147e196c7ff3cf1fffe1a0a719524982644699e5d984a7e79673f7a4de6fb1dbb98bde065d280d364a6b31ce9040de1a16ce48e766cfa16338ecf0b082ab5629ec02714ec44d3c3dbcb6866c8d7430462b}
\pessHexLine{f61229f2129d3a800f605f42e1210c53daba502fc7615f212673febffff6e8f832789f6c0bdc5d185a60a17a450e865d4ac3e16abcc34238418a967c1dd12d78be88f329153db495cf2a19975c4e630b01341f491ed287e2ef8c5d8985c22d99fc8c6e609f4bd9515d5dea7d4cd3dc46b8ea95bb3b47406b27351b1216ae2d8fbd5919f0afa3c3f03a3a8a8e02780085640a77a9dd007ff4e878849ce91f1d3c}
\pessHexLine{20771e1ee280940fbd965c7a2ebf2d8a0611f71035c88a75a91700ae19c24b720386469dd30d5cc8106e30b0da06d9b7d114bcd6094bd71af0d022a0a93a163c2e90b1621a85789587ac28e4261686770895ed863724d7ecdddad1a2ddceaec39d0bbbd9d8ead019da7efddb1680d60df4c79d7c3f769723d9b697ca1095bb3ee0251338b3c99ca919fab8fde63b686d84fb1366dddec9551bf69ce2e973cbce}
\pessHexLine{11f6ba10e6b4a852d35ca66ea35eb9bd4136f6e77df7c8e131238bb6141400768b764592ab99a6bb1c27dd8d344134c4f7535d6fac26f93cd0cbb27bee659bead81b548eb42d2954d64a9dfc18cfe1dd80694c15322413d8038c9b4661d003dcc0f7a80f5fbc78b33b7c31067f86e2173bfd1a35ea8db4ebcda8f8fe7cb6ff44cf70dd12a75a232b1cf4ba3da451773b36871d51f73b5887f4c23023d8c212b6}
\pessHexLine{dffc19ecde345c51108ae8170f7dc9e100f3601782953d80d375c2cbf2495e69c1351d89a9c0967486761e6016a768e018f295c2979a99b3ba74160f5b7bfd2b6aaf356a3b88e787d50b7ba5bf3ffcd6b688934d9cb092e35bd11ad35107ee9a90b29a94c60e9c47d6f7185b97da7dccfcda9ddbce0825b9cb989d244bf684ce57e35d41f8148fd326cbc0cd7533eb0e4ebdfeb2d754f6799f2f6e667d760be9}
\pessHexLine{27fb38ff2eb66f8b2e14be0ca1717c7fc4173a524273b9163381efbd836ea87f7d3525469ee46b03d7546d97bb6b58097c8dc41704fc7d192eb1e70fcb7045ad3f1e4eabf272b76fed391beeeb69067705fd59cadadbeddaa8eed7f21208b19108bbaed72e6e5b5fbc806acd21004b135f2335842c4ddd03fd8b7114da5c86752ac32689d69075e24c442581ddc23ab48fbca55a440dc1b3472d8c523f97bbe0}
\pessHexLine{c4427767d0ea2cbb845e757d15d5c1a674bedf7c62ef117dab79ab73b779db764d355f5458940d76afb2a52c4b7623fbff13f76dc3056249eb5b142e77004d50adbf4bf8394b59866d6224c5d4fc924f8dfde2a3a617345b3771c899ed77081decd12bbd0364479977b64641d7a9b551d67ddadb865ad3ffffbadbeb8ab113ff9bad1ec1a2550f2f30174c6f223283fd012fb95ef2f426f11b7d6b5cffd8fee4}
\pessHexLine{2ef6eb7249dcf7ffcde47fcda0b766101358638da74f6e55dc9fe55de2df69ece84cd225e77195d2df6ddfe3fd07504b0304140000000800000021005793ae4f2d0500007a0e00001f000000416e616c797369732f515241434d547269616c50726f647563742e6c65616ea557cd6edc3610beeb29a637099537eed5a90318418a14680b274e5103c142e04ad48a5b89924569236d12a08722c8ad3f40cf017a}
\pessHexLine{6a9fa0f73eca3e496748ea6fb58e5d04b077298a1c7edfcc37c35991157959c153a1aabc14214b173f0819e5afae382bc3e4b128c35a548ef3e0e433b800c56f6a2e430e790c4ac875ca4faa52b014f28297ac12b954904ba8120e5c56a2e45071a9f2128a328feab0f21d21c3b48e702bb07225aa92952d2d65642b02218bba520b3879e048967155303cebf2c9d5d5e2d9f38bc7dfbea0b32e8d29078f94f0}
\pessHexLine{ac66b2aab38bac48458ce80942377959f2829593a9a72c62192b23b86408f8185199cb30cf10055ba51cf986b4dd71b60c8fa699d7d770062fda82bf85975f0959e108ae978e13f118997f2d23dec06b896bf63ffff116dc1a47df4b5111cd6b0fdc2d3e5f55ace2e0e26e90b07ff73bbec03702dfe829eff812383b7700e25a4203e78fa00697c63b1a6f71652d35d2455d44b4b501013b328b03cf71f24c54}
\pessHexLine{63bce868a728c5969662b0f292676076061513e99841832342dea80e6007680cd9dd9965678811e0100d115984248e067a3baefcfc0bafb32516aa0e43a2a30d008c76ccc929cd0e3d02abd6388537156c701832c5156ca026751a237ae695a8127cfd0676bcccc967e52bf4c7d46e90c78144b0dff1856ab3cca02658381be87dc2f3fc0e989e993e2df5099ac806cfd04c566d601024487b732ef4e4bfffe0}
\pessHexLine{aa9542c80f318db2a29fc4f12db0fc64f9bfc2987016dd338c9f18ba538ada10af9d5e76ffc87cf9f091f1c18c499ca7d14c8e7724d41899a70919c6df6079b3f964b26244592752ab4815b87891b102bac87b0b029182dba576ede96c1b7cd22ab4d7891677cfd78fcc1fd9da790a4b51ad1d4fee5b7389e534153b72d57610af445f9076e3543f6a3b02047e249dde48d744966804b4c0d74f1ad6f167912c}
\pessHexLine{f54e2dbe5ca62dbcb4e8fd514918944e7e313b0887338956981702633a8b928ddfc70aa08d854127e473bc113806eb6800ce014b7b4ae59e632194383377a33c92f3d66f3a43e5c86956a68d7ec857c817717df80bff5abf55fb0f7ffbb815bfe8983e824f6e6ab135d10d267981272121d44fb9a1eb63cbade13e341d3dedca593c7a6a3812c439604591b6be3e4f572633613e4d24c244bbcb5c0946c9734f}
\pessHexLine{de25ec618c0e3df5aca661a4d9168d63a848cc10f49cfa3ceda564e104b3408d001e5e6043fd3067d03177e8926adc6105eeab085dc8b6eb307a1b1591785203cdebebfbddbbfbf7bf80f021c6bcb377eb61d9b28706cce8f03017ee01c37876eab8099518453625a77d293abfd245f5892991f20a38d9b89fdcf59e84a1d61370d7b36be2805b5f759b96b64f98acc1c58469a9aa62fba51b384e264fbd0327}
\pessHexLine{0c94d7b67d18911e6775f76c6ed7b10d9f6bf9d054504bb135093961ec771896f34a61656e5b5c74fc2466dead14e39ea26b5b8dc69b6454e21b9b36f345e2efdffd4a9e9d45d9a0e20d8a8dae83757951ae313e68d7d488a15ce01943b1ee8106d4ec9246b7b7566cf5f18a3d7076eb85b6b6f570919ae4fe96243c55b41a8215a64c29fae9e1580df1a66032c273c9cafefd6fd0f84037e6fea73f6f93fd8f}
\pessHexLine{a8579d90630dd868b5bd639180e2158ac53ac51f4df09bc0fca4015b54fb866c22193ca87f8d8d18a651830e4facc686cb43f889b05746df53611f29e2788136bbf5862e329dd3da8c686da822a22f4e4d35ea5b64c2aed58be0754abb7632e39956343a04dc556b89a035bfeb6e13b1f42689c127ac1de33013097a332ac3d45aa0c77cfd9dd5a93f2d79b45ab7065c46f47fdb0fb8ff00504b030414000000}
\pessHexLine{08000000210090f584ebcf080000e619000013000000416e616c797369732f52617465732e6c65616eb559cb6e1bc915ddf32b6e56ee96c9667753b425594ca04c1c38803d9ed8939521378acda2baec7eb9bb9a94941960900403671704c832984d80245f907d3e455f925355fde2431ecbe3e8e57ade3a751fe7dea245926785a4674c46b1983b67298baf4a513a2f731e0a16ffba4a4329b2b4747e295256}
\pessHexLine{5c3d4e6591e55703b1b9ed6b8655a1f354ad1132ba65facbac48beac925b66bfca4a21c54ac8abc1603cfa193dbec438697909c7029af348a40b9211a73261714c459649aa4abe2091eae1dfbe38fbe2d96859704e6926b943a3f12065092f731672faeaf1cb972f98e4e56050721964b9ba18f1cb3c4b792a05535d4746052fa32c5ed0d475ddfec2845dbee0e1af782e23f25d353948b334cc92bc926c1e73}
\pessHexLine{5af02571a31fb2723aa19b3ffddda69319bde02c76e622ad9547398dcd589c5d90bf478acc248b15d44d399647a3f684dc86146b8211ffa01dd3bddcde23b2a8d25d81bc07e83651b0c588bec8d21587c9580a554b7ec10bcab3352f4679912d2a9829c4ac588a501d81159959c9df552c86412903005c9870e1525b252fc44aad85d5b282277a3ffdbea215ade99a04bda1b7146ba47ffb7640f8b2a20a5d97}
\pessHexLine{4ea9b2d159d59d95eaacebce1a9d20baae7bd7b6d9a8459f50f55ad001ad5ebfc1dff5ebb76ac1eb185a308bc489d2c9416b958aeed39baebb42f76dd75d6377dc75af952ee7579014b115a708a7599516a8cfb456a6ad4eb6d6a6adceb7ae4d3b36dbe18970f820c91641c84aa3d246e493d68d705e10cb401d6b614fde068d4d1156176b7ad5ae4baa98ac4bed39fbe0d83b12b6fa43ad9b0f89fb5111e7c4}
\pessHexLine{243d819c1241cf284be3ab1e40f8d0390258a41758b3d727fcc6298c4bdcd9216a17a8ed7fdad9ff03963ffda0e53f60ead35b4cbddfbc9fcdb61f6dcf9f620cb5a22537466063630ca56e56ab9ba94e587742d5419bdd0f67f356dbf39eb67b8c68594c4f8cb172a6576ead553a99839258d765e8865d37dcb2ccbcc631afd59f25fc82b5b3f794e1cc99f7ad50ff3bab0fdc6faea8ddbac0566fd402265820}
\pessHexLine{6cda0d042296e7d0aec5df050bb10ac472b96d0cdbf1f5c2a5e0f1225016d1ddb849a13d7b778a1ae2f861e72c225d6df56addb56338fc47a3fc4eabcf075b900198b32240ba014c9d43c9ea4c662310a27bbbee342f58f816b9b5ca73e492930da2211fe9c887e976bcc43bf6c7dec3c3a9bd1385339341108b33df562131c35a5bc5e0cc9b4e27b622db99deda44bde991f5e66436393a44e32d1a9efb00ad}
\pessHexLine{18adc363b75e8afb2f500b2db87dd776838f2b7cfd00023652b04861f84849298aa720ad124f0571447cd0f3159da31f5f8a52f214850e439554a5e25dc5535e962af9b6351394dd8050d5d350af15b224b9ce3052a50b5453852a92749a6ecc858aa89041288ab01232d0f3b5d16edeff91ea9262a8e32dc7d03ff1f794bcb1afdb5d49316bc69a10bf79ff1d15ddee9b3fff03dd9befffaafea2ad57a3d742}
\pessHexLine{6e24e81533550375c2baa2491dd4d43b064e7fee94fc23f7d83d1a7baefedaf225e58086397afed867680483364d6310659c6c2e196ad09b1ffe950f23fcac587cf3c3bfd536552e15095fa0bce401862b1efc260cc95aee290c6b8783b2d764b9868cb41a6ab7a7fea9db9b11812862d32aab4aa76b3e4f7b32bb0b692bbca7975c3a1acd76a4b9f6ee58177d76adf1659125eace80b587ab826b5e64e78f7a}
\pessHexLine{e431dc0c7b27e650d2a6faa2dc8502bd5a7951de984529fda4f6af8e640b50333c119b1c106d56207bd21a0141d137915ef0dfff686437dfff85a221ed05a8c30986a9efd4e35fbd5da7811efb2396771cda248c2a5daa67433df9481fac0443051b8459f02528d3f80aae35c4d6e6d061c487bf08cc0f5430d008841208778f0a17bf1e7e353603a7c4eb0688b66da58263f7d5d1298eb6d06a25e0085ecf9a}
\pessHexLine{5b5b2a75c57c29915adedcd3a1e1a4fc9eed2439727be1c882a5d03e77caab24b17b696f5bd1a52c44289f6569f63c7520eb794a01be35fad64ead5a70d1f6feb79b44e92f2be14343ea69b0d55a7dbf2ef06b42307ea34cc3cf75bb09a8fddb7696d7795d6b46aabc7ef387ef341d3408dac4bec9ce5fc373109661c181054e3375e1d3302dec589ae3da97281eba31a2d5994c1a26571c5254b9e48b01aeb1}
\pessHexLine{bdd01b3f9c3a384094841f3cbc5859aae71832319b6795d4ecaf389b96b86b15b33dd40eb181c1734231970da52b97d160f58d54f875bebf49ed1ddd6f72ed64a278564f74947caa31b7feb85091a1cbd126cc9eeecbe8fee1719dd14d3a07ac2e9b3fac73b977acf33e92b96b32b97aaa7fb64cfebb06976f804ddd1a9a01661002cdd4751b3806cce1f1d12781d878246c941084c348b9d11da4742c7a87dc}
\pessHexLine{b651783c850a9e6cbf45e08cedd3429f1367aabc9e98aaf8a8ef3696f6267bb7504630d585b20a28e0d809a386f2448f811b71a72a3b99e3a6bd8c7e4bb8ee97de11509f91fbed4d5ede4b159f400f7d617d92fa54a639436e4d17e292ce403878b998cf80ea4fc81296566558885c3a74168373c4452451f8ad4bcd35ba4ed4643d885971c14748d86918d192b352cc85fe2c27c104a4b102841671a4f345fd}
\pessHexLine{6a34bc5ce837008bc7fa8dd67e7ab7c139f56748815179026b0606a5a9291501b18e808e5c5fd76aeddcbc9bb3a69e99b40f583b2fbb79df3b7a600abd415b70ae74edf3caf30e18bc05e9e3a07bb04cc65d64d8e3899aecf99ae7d69f89a83dde6873060f29ffc8ab4f3b60a31ad881e5ab4eb391a98dc79839e8a0db637f48a8c52deffee4603ef6ddd17c2431783e54585100caaece55c124ef43e0482d34}
\pessHexLine{848ba187e389bf59c8eea5d04d02f57afce94f0e0d631d6a4eebf873faffa34f6f933db7b9d39f4c6bf29cba9f9b3c8fc9bb13733edb443ed900ee19e05e4bfad3e346853f05f667626b7af6917c7df8e0c850a872ca4dcef63e2b657b86b10f1fbabdf33e89b38df84953016f47b02a34a6c7ba00f924f16d5d42af9ee271eda07ec21b3a4878a25e5be590f4689a493d948a78484b16973cc0be58702ca877}
\pessHexLine{a8d5e6b11dc8a2d2a5a41e2aaa5066c5a02e8073cee4bd1adf59ba7074e56f3043c64506d15b69a327844e1ffdbc2b66074801bdfff0f81f504b030414000000080000002100b0c6d8419e050000231200001f000000416e616c797369732f526174696f6e616c5065737352617465732e6c65616ea558cd6ee33610befb29a6a7ca1bdbb1bc0e6abb4e8b2cbaf720db5be1686989b28895482d2527eb5b51f4}
\pessHexLine{d03e408ec55e0ab47d82defb2879920e4951a26df9276db00b9be4707e38df7c3309cb72214bb8e124dd14ac18dc9192169dce65ff0bb891ac4c325ab210422a4b16b3501d422c24940905494a26f01e2c53117e809c4882d2541620621032629cc84d3fa399901bb87dfbeedd00fa971d8e42454e42aab72a73b9640ff84da9159266908a55908b472a835c8a681d96e0115842083378fef9a90bb30ee0cf1d}
\pessHexLine{25e90045c1f346fae4b7ee3d8157e0fbf74bfc984cefc32e5c6b51500a8c089ed4174770014b77c3f7712774772653985dc372836ae423fc60f7836c9d82f7499ded1bef82b7dc402e0a56b207566ef6d6bdcaa9e3da4eaa59a09a826539089e6e1cdff0e9169d4e41cb40e42a47403fe582535e329db24199485a24228dc01f0d874360dc15cec8a73b1a7e47f3320175accf2ffb7db881a2940c93819aa4c8}
\pessHexLine{37b88fe97e4004c452646884e099da5b51093a7d108a0c71c10ac10b9d7d9b608b9d20a7451154fa82a558f3a8a8b2eb5d4da6539bb34b7cd7097a32af6d7b982adc1d0ebbf0fccb1f6ddb73b89a8ea7faea14afda2c26e48122c0d0bb5bede2cc79726d52e7d01f4d270643fef06a384265a8f3de386135810939c8441484a44090e2a33e5a754fe7aac39c46346411ed5aefd679ee78e72b93c63f13c91c46}
\pessHexLine{f73a34a3faf5705aab9efa27bdb3ea9ece53b7ef5d6a1cbb6ed09b96812ec31db4368fbc15d839579b17a8ea6e8f117ab0057720a5b1f702796dc4ba6631483f6ebfb9e58225e36ff73166d945c9bb3482cbbe22936d6ae92b3669e796ca8b24d4d6ad6dad439b826b256dbeea3bc085cc02becef4e59a9a1a377ba8cc099af1879d55e5bac342117bd099b0aabbdbabded9920be314e3ab0634aba07c14f8f6}
\pessHexLine{58dfa040e790b00b0825b0a50b35d8ef7e9de53a776b1e2b1eabb2a7924f63c6293c7ffed3436ca19f018be3e79f7e743de80e46f06dd0034f1da3d42189e7cf7fc1fceb6f2055ad0c9b6147d3e0f76eef932462eb020a5c1731c3eea83a6349962945eee3c897083d94fcb2a8194ad28f6b861c88eb239468f40634652ba694cd5a89efd7df412d46358caca755473846b383d1a28907c36e62b2dda200c223}
\pessHexLine{cbf94db737246da70013abbd723422353c186e4f69897d57835cb93e9a0c15b6afb0d7d4c779736c03d6674b1d6f7dc7d70d0a3b803e348fd1d73dddb38b1ccb14fcf1703cb6469c1b461d52e0a432725a59abb0a7fc197f35721ad6d0fca07ca5a15fe730ef3a0eec9fcd7574e349a365c7ce64cfccb657160e513d1d6c5586535e3d3873a1ea45fd7736b13c50ed3f7fbf14752fbee33b488d365819613573}
\pessHexLine{ae8baae2ecd411a7027189f367cb802af584c970fc84f7fcbd466a44e35aea160dbf51826f1822dfe3f5aca93e6a94be026e917a00e7da582095e7c87faea21adb4983ed76ebdc74045de03ae34dbe9569ed859a7a0e9dcdf1ee05f8ed38709bb8bd72c00ded401d77d3ab2ad66dbda50544465764a7eb378ae6d6ac77c82e3adffdcff6746c81c48ed20478d052f5784ea05ebd7970944af7861a6b6e4f4713}
\pessHexLine{eb29177662de31691b9e99b24d11efd45013f742d7e9ce71e3e74255aea928f2418154558b291d1221b76397cd04da24a687115e4229b45024c9e35964afe04fa38af4ff570d28de6da90343fc552168515e5174e2f2f576b3f4aa36b05531959a0b786d072cab31d9e5e6a6f7761b9fdad8d82d97ade213cb9230aef297043a5f38a6053a336ad8701ea3954cf82e8defa4b8d2d99afecacca267061b8bde6a}
\pessHexLine{eaa67a2a3303455bbc0e305fccf64dccd83fdc7f7a7630a2b86e7d000d20d4119234340df044151dcf583df37a07a8f3a882991df7f1d7f5003d571f220eb8e09cae02c95609e2daa4a07e577d23c009e480c543c6ba0d86ec20adf49c81bad33e3aef3ec0e16de797af4e87e2d8d7fc75e65f504b03041400000008000000210049e8649c9a0700009816000018000000416e616c797369732f5375626d6973}
\pessHexLine{73696f6e2e6c65616ec5585f6f23b7117fd7a798bead9cbdf549972b12236e603b725de02e752c032962380b6a97d2b2de255724d7b6140428924370490314299ac7227908d016e87bdff351f4493ab3dc5dad64f95f7b450d18e292c399e1f0f79b2129b25c690b7b92a533234c70a064a4b9e57b69aa2266951e16a34c182394ec8835d98f4ef60e5e1e27d88e587ac0b51563c1e31b6287420a5438e2a960}
\pessHexLine{f240a5a9206d4bf9cef6935fc069c24169311138eb8990796121aa45417353a4d68090a024072e2f855632e3d20670a0b4e69195dc984ea40a89624aa633b864a988814973c5b5096070c9f58c14a942471c9831641f7547b860aea5018b1e9050875ff3a828c7ae1265d0adc2462ae3200c649c9942f3d84757a2b488859c40214d1145687e5ca49008833113dc041d5a118b7066cee48c0419ca5b60a95110}
\pessHexLine{253cba70260fd121c1357a1a8361599e621bfb95e619bafd64bb2359c64dced0e9e3c17018b4f643e55cc2d16ca4453c687cfe804bc3f745d5d84b27e88e4db217ec0a8e59cef54b151729d3f01b69f984eba1d54564714d4edb8ded3fd52cbae0f1c74a5f3827aa79c70933fc25cf1446b5524932fb453ce1d6e93a56e94caa4cb0145620d0ea5f41909b1b1c6a95eda74c5e541ea5b85734dc91e81b46b3b0}
\pessHexLine{6c947230b8e91404c36da8f272e919bb3ee24cdb11678882deb3a7f4b72670c2a30f786e137887c63a311fd70882cff660074e6739ff1cced0618b2dd83b072fc76e0a9ff75ba765afdb05cfc16b07f660f1d59fe158abbc0b3bbb1d00afbfb378f5d7eef633587cfd13e44186ee83372e10bab0fb2b58bcfe12e63eb5c110a8e6d8f3b70aacf32e7da08ec5eb3f90d0cfffacfa4b1b7970c5c524b1e0b9895d}
\pessHexLine{54812bc8b5b86496d798413c97ab09d538ac7079cbc2d00e3c7c714efa0a71b5b3b6c4da4a2d830c9334f9618bd87d8a716bb620af22b1b30ba319aad37c2c90f08b1ffe8e9603ab91ce219fc2fba15f5a59fcf00f12ba82b355b09ff0df3b7494d1c719188accaf961e60bb0204c5c060ba7219e30c895d44fc00513f98fa63242a0f9195be4914c687362ea498f8704843b8575ffdc535d1d7528d8f180fcb}
\pessHexLine{79fe9c6b15b238260b851cab34aee3841d2ccfd11cba83d02cbdc11c34d1a0c7290ea2935a61b4426c8f666184343390ccd1721547ecfff95fceedb3647ebefae9e282d369a4c3acd56254203ace88ce29085dae512081ce6b267f5430698beca490c148d81639abf14326f44b46e117195f0ea3dd25ef8d3d403fd7240013623ac468b249bb37a74dbd6e29ead4d0ad7ec35ed8839d124c14f45318c23ee1e9}
\pessHexLine{d5f767bf3bf74b5c7d265dc7e7e04d5dab0b671ff24f30ea3045ca32ecc4f8822c41b778f513823a21a84fdfeb7f2abb7ea91c20e516060436049fd2318febe438050649de92ca48ca79fe82cb09e68f696b54130151c09b96c4f8d4f3de750ce93fef566235c207019613aa6ede8de835a591ccd7a980fe0641995acb9df53cef34e00805c87668d9a59d2d72a03d836294f8e00d82c260f421e9060c097189}
\pessHexLine{85013323b176bf5252a69fb65c995d4f388b0de597964ea4765b0eab048282c72765e84ce947a9d9f3869b1ddcc0ea7b10e4bfdbdff27a4ffb6f6fad836633b6ba6ff5fa6e6f6fc8df0376fffdd02513473fda02a4a7ad61a046b4d82a0f398ef957b827fe889a06a7d2e232b71a4c3675895e0269b9e6b6129ce8f4ac9a4f564ca2a3c6d7b42324db5873a64bd9a57292757912537bb3ba10eb650861b7d252}
\pessHexLine{1ba3a4c1aadc473b4609cb2f1b5991ba861a7fc8ac8fff0126225b0a341f24d47c9482e750183ae9946e6ee275ffe1bc5ea7f0f73585adb2b89fecaddedd54ae367c9dc80d55fb3555fbeff41c46e5760fcf04b713b6d2d8809540b4e4ec03182bdf0463e5ff90b1f27ec6f69fff72ebeec240a425a98d0c6d08fa583e3e8a88c2296f13f15e1ae299a2b659d5d3156adcc6883b4970f18618fd7fe7ed33b642}
\pessHexLine{dc8ab635337d2891ce631c2270d65ffb6bf8bebd56bfc06bd37a9966415a56da86e22d92679beab41bb725bb4fa19eeed0bcaccc3dc7f6edb71ba66fe23a9dd7af677460bf9e05bdc5d73fe24f7f855a4047c2ef402c5ebf2611df6301de5e40ec7c82450da65d3a9eb704fa1b04daeada19c396511c0443ba70554964bf5910cefbf61bbbf8f68f8b2fbe6908bac4d6a9bfef27d64f46fe51052b2326c8fa90}
\pessHexLine{cb385788c615742da55709f7c0f2575e092b3347cbdde0d798bb487cc36504eb10d0356283968dc81bbd09e4fde775a5053a71b3a2ac424e5658ab4b4bafb7e5b9beede777a2ed119565592930b5677853d794da298ccb7c6eeb12d18c8f9a2252d78ff668c4d3d4b4a73f0455758e7d14ac36e4f1d05f626a25891f3d1e4dcdfc8e7b3b58797638a9de7e8662ce61ed4d8a8fc722129c1e8f36bf56a1ff9dd6}
\pessHexLine{0d1bbb999e85fdf0d91b41e705dd2f5af719c2e7c5129f6724247ca892268a882e26ceb892cc1ac965dd67d5051c679108ca8a6e29f66bad8a1cb34f05fafa4e1c318d49a6197c0f27ff0927d3b40d4c702f641c091fafb26173229d531e9d073d44d78ff8bb9e4757223eb8a67d0db08615bcd44ef376ef95e9df9e4df1f8055e5a5dda20ae8e37785e4a0333d5e8e2e6187437b3ee8ef3d98a95f55a71fb39}
\pessHexLine{ac3eb4dd75a67b08219be7d2c75192b05765fbf8d1f93efeaf333efa4aff37de36ff0d504b030414000000080000002100d0896d3232060000262400001d0000004175646974416c6c6f6361746f72436f6d706f6e656e74732e6c65616ead5ac16edb3810bde72bb8eda5050c7d4081eea27153a04083cd265bf450142a238e2cae29522529dbd9a2d73def37ee97ec909414db89454ae9c56da4f7de0c87e4}
\pessHexLine{cc9036af1ba52d7923842aa8557aa9f0810469cd190faf3e0095d947cb45b654424061dfecb8aa0f5f5f087a8bafeb9a4a7676a61a90fe3971cf49f79c7079a65b991735234c9d1122c0124bf50aac21af5e93e79fbf5e5ddcdca08c2c3458185cca6e2cb59069a02c97b05d20959004ac126c11c519fc0358ee082645d91438ba805fa4411ba0eb09ca5bcd2d98d3da5c5a5881ce0bdad082dbbb71e95ab156}
\pessHexLine{d03df429e45b900632aaebfc56b5928daa062cc60ef406c2f8d2a0ddd8c6b42f819a1667c44fa1c905c895ad165174a9690d09aeefc92778ff009d308025fa60419bac0021dc007241ef546b1751825fb4866e80a519f0f886728d46ca547d8fd77c55d91423ef5c584dc6dc2ce615779be52e37fcefb41874ecba8be204818f5253b9cebeb5e0e0d190bcbd3a6fb960d9adfbcc8b6ec08b183cc83b924d9267}
\pessHexLine{5028865b2f98c194967b854828b4c69cc995bcc6f08739d850d1c2620ac30f698a9d21e6c1d61c66dca6dfdcefb8e4a6ca4aff4f0edf92b6df35467283a1c3d1f9ff4ce615187dce306dc698173b285a37b8b088afb10021238e166adb61d3d4fbb49c24de67e588fa9f9a4386797b9d6f9566a7d7b3c7852ce390ebb8a856db7ccb99ad22a23e5b440bd83d3452bcee8142a975dba4391ab05d1a18451bb008}
\pessHexLine{8c57811b6c5c32c3eb56582a41b5a73d0e48fc0076212dda30b1491b18f91aeebabe6214ebb28ac695ccc28cc4c531b7d55c5211c923d7602997c0baec5d723b9e7307fc90013c250a775314025f54ae9b4bdc309ef27b6312a6ebe12ec395de8c94d4873bad234cb3e2f752ba8de8d67bd4023639b823d8343b3d699ab56f2d95b6ad2798ea19d3ec74757e829d9e91de26bba4341eb887d5e90a53295253b2}
\pessHexLine{ee2db61f79a9946d348e6a11c7764d5e54b8a045853e74f92f058a1ed414fb94d4947944a325e68b45ba4f1d614e153f7781182980a7ab78cf9cd66d3856da9c3a1497aba532d6642e8de7e8484857e38be880e8b3fa117134a3beb9cc4c23b88d65ea0167352d4b5e44556b700ec455032e55d58f2fc155079ba459d3665411b7f45d42817203c2c5a239157882185b69c7d0146fef0bf7b0efe3537c1576d9}
\pessHexLine{25d4caad6755375cc426e6714ec2d1f271623fb6492c9692b00e990ddf287bcea5190bfc294a34907b8dd6072c06f124edf7fd272cb9063b64ec2abb74173ae549d4d01ff50209ddee117fe897e64bf865e7fa875ce209f349fe7ba9e91e0491bf54ab5d67f98420cc97705544b32b57d8134e31a7c909bdde093aba1fe23063150d0a432466887c729473d71067a542d43672f1f14040f8ca34c3b2a9a91073}
\pessHexLine{884af3953f8d6cb9ad1204f64f00ee3619982fece927ed9ef601cf1d53b3c43049fb2d7e4e6dee0e60d3a47a05d3ded6dc18f46ce286e95adfb9fcc786327bcd1e9daba64dc4651849c27c9ce4262d81932144afe78dff50604ede78e0c2fa29fc94e3d6498990b94c451b985a3aa1d1aa005c8472e52eac93be5a38bd98b6fda39c32a65116cccf58daf3b6e97d5ade3f3d3f51e34915e6f018ffd306b5fe49}
\pessHexLine{5285aa4083b48967640bee6b40d778241fabef290222a7365b2df16890adb4daa621b1d78494fe679f605de54b67f47d773ac3dd904d6f871aa49b58884e3583b3b8f78dec2c7adff9c18e16761ed57fe730abfd0ddfcdcca26eb8c1a3e7fc68cde407e3826f60bee9596c0de1be2738e0b724ee016ce256f374066f92a596fe0225a3859feff17bd6236c4a893ca2840be6784fd2f8f19db76c057652237b40}
\pessHexLine{9c702f8b47b602d8fba977da817639e766fbd062e2fdf6a1bd09b7dc87d6b0c728316f4e36d8f1bea0cd52e9ee172384cbe1b723fec72484b45260af415ebcf8ef9f7f09beb8909b97eea290fdd6215f6654de9117652b49415eff8a1f35b5b8820dc96c55bf97a522f9cb5e8d105b61debed01a6d3ebbe4be3922b47716df82d25093ef41fbc733cf723f6961d018e27c28f67f2ed3f9e0516e1874e786e0b1}
\pessHexLine{83c56e04cf3f7fc53137b0738b6129289a2ea8c88a4a6158f0d11fad725725b8a8bf603192ee6b18e3f4069d43df3f4ad835bed94610ba42bed3dd0f67fcc875b5f221a87f79d6bf7845be3b0711f03f504b030414000000080000002100fdaeaa409a0200004b0a000020000000417564697446696e6974654162656c69616e436f6c6c6973696f6e2e6c65616e9d564d6bdc3010bdefaf98a69704827f4020}
\pessHexLine{2d216ca1d0424ac8a91465561adb62654991e4ec86906bcffd8dfd251d3bdeaf40cb6c2f8bd77a337a337e7a1adbc5900a5c79744fd9e6ea93f5b6d0d5829c457f1d9cb3d9067f93c8588d8566f615ff85d05777c5ba6ac0902e576b1bba7cb03c77b8e0e5ae436f66b310c98fef61780fd37bb07e967aaf7467c0841980a30205534325c3c525bcff7e7f33bfbdfd0bad8a1e7a746a1592518fe87a3ae70c00}
\pessHexLine{ff0cd17d518bd07b9305e0acd1ab44b977458ae6fc0228ad0b793969631b5b54e84b146537a4832195d02f05e80ed39292a2070136111ab522dbb4121e1d61ee593a2aa24d027ca15c940e29b1a004f0d8b264350b60a840806f58c08a171216fe2bf9fedab160d5d2eaa5181c5bcc221d065f5270722daeac29ad04583b6c8e903861d2ad1c1f3cdd60ce2af75a53ce22cd44e2ce9b234272708f74043e243e}
\pessHexLine{206c61c7888725a9268176e48bac74799f5c08517e6247343a27fa60a58f83e72d453e436c482427b20970b6b34524e3e949b19fc560458ddcb3ed8cb5e4b4b8f1d83a355aacd4350f82fe67a35c288a6c227029ac3fee9bf81ada850899ed470879c5cdb52da6b58b10b2da0b1092e20a2c1fee5de04224b41d7eb4f1f11cfee0b03aa46960e059623b3a8cb30440ef1d1b089c9efefef90b7861ee1fcfaada}
\pessHexLine{7af371429e55e89fe0b4ee3d68b8fcc03f1d16dd5286aab4dd675f0750679b6c00a54d61354f89f73cf96a73b6be817ae40bf84a18b607829f7818f26c2df0fcbad9cbc9986618710cf70a06527a7f7c9a488da8a12e5c0f358dd82d85a9241e8c62e2996a5dcee1fedab1230f3761a5db6035f1ab6f7d286ca34393c6ab06adcf43be6d9ec362ee3cad23f320c320a602cfb87e19367f433d34634fba77279b}
\pessHexLine{850b781e0832e00f504b0304140000000800000021002e23889c25030000ba0900001d000000417564697446696e6974654162656c69616e4578636573732e6c65616e8d56db6edb46107dd7576cdd171b50f90101d2c210942240122451fd5404dbd172484db317622fb21423af7dee37f64b3abb946ccb1149bd183279cecc993bc974ce47716b41ef0385ea0d598a78bb464d60df9a4ea3411b2192b333ea}
\pessHexLine{b1ef106c751749570ba735aa78bb2367c2c9eba58635bf36066c3d9bb90e6d792ef27371782ec8ce7cb252995ad46e2684c62822f8166310af5e8b9ffffcebe372b53a95b4dc290ca15260156a5d74cd992ac430367ab0a171dec8b54bb69e8f40c96ed10794219929ab1d30700b7acc9ce2fc506089b2f36e0d6bd214f783865790d3ed99e53d6755b6896dccc7908d86b6c55a9e3286ec2f1c360d29e27ab2}
\pessHexLine{b40d785011bd5cd3dfcca52dcea7494fff48f4def9415f1f92414f6ae592575865b9d4102bed59e718ef1142f2a5db2a6e12d4b2d46da2c4cf59352a57b30fedee71d4477dccdf3d52bb89d2726f80a66f584ff9a9cfd76888756729f75d959f51f6508291dfd0bbf9183ef0c0a1843868f833d8af2ce64576cfdafc00b9b6cff3e4b1a5c0950fc7be19aee20f5cdce6461819a4d39571619e5e907cb62e7943}
\pessHexLine{48f3e4baf71926b4deda5663a8d68974cdbd7d0cf0624280062f73a1c8ab44517a6cc8e2f9397de7808d2e5c88952ddca9207ac22a97bfd2e5f770b39cc11ed6d7543ffece945038a3093aa0973b54a9af0b2f6be83abd9f72704a39aaba88a03859c3f9e93bbed7df0fc958009fa1a6dd1f65fbf3c81ab7cdab52f3191a9e2b84daa5dce6a0d3a4f903785cf2a2ef93e3e288a4be6294a98f7b7e012324a506}
\pessHexLine{0f415a1b0aa1641a4349ce48f29ec09dd37beb0cef24f9c49be060b9693c2145d617f6c2111cee359ff2c7cb5d4eb910c9f29404717dfddf3fff0a7eb1b4db9b8a47a5feed80bca9c0eec57593ac50e2f5affcc740541b0ca28a1bf3d6364ec89ba33521e2c6bbfb653e1fe2ea7d96645bd14bfa858f6b431a19828e978578e81d7cbf2ad4fc555163174416a29e7fb11c8414548e0576398e827d747b0883bf}
\pessHexLine{45d84b87bbdc0a0b0dec5f81e62bea48e5cefe945cac421eee2fdc0fbcc8c8866cefd1ce69007716771debc09a412c453cc0ee7b76fe42ba6b4b1ecc4f57c717afc44316c880ff01504b03041400000008000000210020659691820400009f0e0000190000004175646974496e7465676572486561646c696e652e6c65616e9557cb6e1b3714ddfb2b5877e300c67c4080b4b01d173510c36eec208b2260aec8}
\pessHexLine{2b0d6b0e39263996d420dbaefb8dfd921ece43b52dcd48dd4800e7dc07efe3dc4b53d53e2471e5122f387cf621a60b8a7c64baf30f4caef8948c2d2ebcb5acd2d9caf82abef87c696986cf55454e1f1df99a5d7b2ef2b9e8cf857147a17152555a687f2484e524128505a728debe133ffefef5f6f2eeae78ed47c14ecbe425fe4ec508c438651b6ddc42526047d238934e61426c09e8b30c28c85aaf28b15c06}
\pessHexLine{93389e8ee19646a752ce7c03e353fa222f2a76294a6de21fdeb834aad1d2da37490626dd19dfadb7bfd89c4c003635c145a9107f138d77a371d06bd24621544f6c91851daa7f81c26b32ae501c92991b7e1dd40cb80966611cd942f91090f11d7adeb38b9cb1972b564d825345e0e89ba0b6a279cd149bc0fa25dafaa55cfaf0b043f7b8c0633333e970fdceb7718e3b6cdc04940b85f5cd13871298a2cdf156}
\pessHexLine{346e83a9f823b98758644de35f972695c6c968f86957d8ef8d7ae0741602ad51ac9a57ac253fbe52f73ed0f2026e24c41dbf80c49ad50e6db725927dcd950feb22f944562ab636f675ba0f4b5a2355406f87f239b8eac32a35251aab80abee2e45696282d08e3b3d47cd83af64edbd1dc1bdcca0f22e854c3921973ef2c4bb7a3087bf8b2e92802e939696a7e3905ee96135945a21b991d9b67ea7c852f89c59}
\pessHexLine{221691aadab2744dc581108ed3096c2a9183d25b84979daf508b59603ad5be6fcb03b35d671ee2205b0edb57451caa567504a777fa2734eb9c2cd933d91839be10a8018313e308701c5889f53dcd10c243741e58c66d47b64c836e22354db78f0db9d45412e36a68932d3abba79acf1b8db1b5e18c6d95bf822c2cee739742a3c0de0cdec7a4936d070c793c482e569855afe4f6c994fd899cb57e4ed8e92f62}
\pessHexLine{ba53b911ac2950c5a88a3866acadf5d0bb370be45439759f01ae4ad60d323c362c06818fdcb6fcba98832e6ff314e415a974800945750dd6daebd2c6c286e8ac99a7317fce29c1f53c056aa64ccd5d0fe476992c80410ed730b1ec26de6e64cb8085c60c90b8c284ca0e98078e7cc23a90fb656fba3613bd2b43cc759eb0b0032d533093157b3f10da300a7985ec8ef9f32187ba703ea07ccc9f791876e871fd}
\pessHexLine{9dc486026b94c4a4ee4d56a32237b6690c22b768766c8f458d7f88604d1d2b83a61b231ac5a3398fb1a9de1a464e551bcb53b91fa0d6fb87a6deeb2dd60eac2e037a6b96bec63105bb9ef67580d6a86facd053be0ed0b9016bb69d79a0bb0fbc8efb9d6d51ff2b00e7982cfbf53ec3eed18e22eb7643905447116d438e80ebbc03ca8815bdfe029d731f84c35367f3b2699f3a4234cea2bec5c9c93f7ffd2df0}
\pessHexLine{e1d23dbd69b9ed67e1de14e4d6e264de38a1c4bb9ff05375ac21b02654576eee857c33281202ab835f5e86004bc7d72646142ece184d5abd15dfdcf7e316975f579aeb28b241f5fce5265c0bc89ed22abbdac236ea7b4ff11cab03de10abfc94b9b0043b2abf084a6f3044c5d7df1a9f8a9807e09776a9c2f48e59df46cf4b473f395e6199055902042fc4375a7dcfc6ff73d82fdaab563f1ce30c37c96ee1db}
\pessHexLine{bf504b030414000000080000002100fd617ef9d6010000f50300001a00000041756469744d6f64756c6172576f727374436173652e6c65616e85534d6b1b3110bdefaf983a171bccfe80405a5ad78742022921f410c24691c65e51edcc2269ed2d26d79efb1bfb4b3ada0fd736767b59c1ccd37b6fde686d55b38f70c7a671ca7f631fe24205cc6c5fbf4545f963b42e5fb073a8e3c7d672158eda4ba75ea55d}
\pessHexLine{558a4c96718dd4d521d561a883a5cc3754e8ca80e10cc061841295719610ae6fe0e57ef9f0909fdac8914c11b99043ee34e43004984e7ffffc056b8c4bdaccf29525f3614f35cb15fd80e9aa21d070f35e3e958abac400792cab2fb4622866bd0380587ade2ebd670f933b1b82a5358852cd96a234913d56b01ba9df2683eda8bc8887e4faea69ecce8f27b8e5ad0cf13daf4b99e2a4f71929e041b7f3720151}
\pessHexLine{da75596c2d858b1cd846af0acd1bf4e10cd5bdc7956d7b358fb5f258841af5fc224a97693c5318d46c24917f7376282c36ca3538ff1f4a738867e812e4536324d33c68e5447b2b956701ae64337ddaf27ef6b90fdb1b5fc3e163d04c51495ae3ad017a7ed5552f0fe24e0e152d13ecfa8bddaefb6d1bac03240d7df8030c021d2ab9546d72d861f79a83c1aba797dacb5fd1460968e19488cb9492335b9d32fb}
\pessHexLine{dab00cce0d99e7bffe856fcf73ecfe91b09505463402122bb053ed5b123fb1ceebeeb557ef2663e31a76c9a000fe00504b0304140000000800000021000e02826b190e0000944a0000190000004175646974515241434d436f6d706f6e656e74732e6c65616e955ccd72e4360ebecf5368934b52e5d203a42abb35d3b137d9b513c79eac0fa994424bec6ec692a82125ff24956bcefb8cfb240bf047dd2df107}
\pessHexLine{7d99b1dd1f4890003e02206dd10d528dc58f77ef37371b09dff4bc1ff53b617f7ccd595ffe348ab6dcc8b6e5f5f8fe55c8eef4e3cb963dc2c75dc7fae6dd3b39f0defcbcc09f17eee785e8dfa9a9afeaae291af9ae285a3e1623533b3eeae2abaf8bcf7ffef5f6f2febe346adcf15a3e73f5562afbc50f4aec44cfda4acba96f2e40ba2848f0a9aeb9d61741f0236b595ff3a6d29ca97a5f89912b360ad9ebd5}
\pessHexLine{04f7ac1b5ade1ce68185585552a84744e0f84e8be5a8df28f6523602941e03a39d7c1a58c7d1e71b36542d0f8f3f28aec19ed5c0845acb8365265d2b318cd58b187b98a31af720b1976d13198f29c0a9f7e3c8bb61d6ac92dbea858bdd7ebcc84a044d981a5bf4d5a3e8d70383966af4d60384d72038b601e35791cdfaa794cda6655a973bf8aaaaf1cb8b1ca072260e4eb9619a7f7c91656dff8f9878854a38}
\pessHexLine{cb07050ebbe7bae49f26d6de8245352ca592aae18aaf879ee107774d8e6a6091e9bf875d2e7bf8a7ea6433b5d3e9de984f0708a70a7c474e0a86588d70c5d487a981702f1b98d4eedce92807047fb52ce451f1b19ccb545e6205ddc8be567ce4d7e2996f60b41176ba97bda8811e6afcfe228d6ee1abaa03368b8e7c3fa90136c4c6232e2d14ad7170d02e33dc3837b8ac06b587d0a6dd2a0e7bc09b233a1bd9}
\pessHexLine{8e578f667f5603cf70653dd77216ecdfa78b14ec237b6cb9c7c67c6416ea81469ff99d155d44f3454202bc8735721ac1307aadfa4739b2d68d567a6e785c05d50dfa275397afbc9e90cd4b2d763d6c4b2b0263a2e31e90b55448a74ba7bc06c972d27c3bb5cb8feea63e193600f9a8046b1fa47a2a8dbb71471de8801759a80afbbf770f63162330e2578728488305d8e515467f01e64898b1967be01588c2ad}
\pessHexLine{542f4c35159c25b5d0b0531769fcb007320b1b71060fd3632b6aead066c46fe06005a6db08554f620467d98a9e27f43f16baddbf992dff20c690d3cc324e1fff7d35ca4a341c4c95dda573dc3d2693e4825b4b7560c10608127d965fe4709e8e6344ba9041053163402d9794108136b0ab63946ebcd0c64616d8f70e429cab5299ff627304e16187f222ef9b0616abcdaaeb593c3641042d87c416896709067b}
\pessHexLine{817352be6cc0a7aa105dacd1356f5bef7219c6bc3531718b6e8b9a55fc1933f124634ebd0097ed0271149dcb411fc4b8ffc94a5f9a792aa477b1457b46e3702d0bc16e230b32b031118c9a63f12057d11b042331dd3b815b25778a75f36ec78fca5af60d536fd646e03059239d8a0cac7e42764ed86bed9fffe66f659d9be78e6b580877de76048e8dff1fd68a06c2ca483cf1b7ec4a4e04c0b34533e567b961}
\pessHexLine{fae916165dfe2621790e0dff2d6bb71f41f9c31109a7f330ad875c03c1844f99b134ecf83a11ffde260fac7fd2a5f3ee8bd8e778f42e22fcf8e3818dfb18f3599ccd6b38263ab1a10e90e3e152b8910d863d5755a4f16754ad7c81ba4d4700870d6a658cf52cf2de70bb19ac49437c7ec55eec8fa306bc03272a07d9bea5113ed95c273ca2873afa16a3fbd59d524932dac3a89b13baa642e347c2898421e24d}
\pessHexLine{2ae822703df221955cb82fee202b35fab8e12b0d5cc8f372effb5dcb675357bf7325a3817ac75e305669dc614f4c3ad71ce1f92bc3050cbca6a03dcd24f1c7b195c498e04a9ef0f758c19bc3b1f40966e6443808d826c135d45b013d5cc5609776cdde80e35c7e12092a577b4698e50483a1d4cb0ef27a9d9eb7ec987a826a7e17c83503c081358de87731a8ad1b7d5a815b9041ba2e4a7a777063a014d61366}
\pessHexLine{c671e883ed24712460a148406d5b6709acd5d3904fa251b7061f0c1003fb7c0be34b8f3a0f4bd934102761220906541d2cc8ee3bd6b64e8b32e6f427a0781766c543150667a3c476cc973886b396054e924e6fc057b9ddba8aa0149e9ccdb7b35c36c27d55673b7c87d64ac88faed85c04e608e94134e3de981a13d1ea05bfcdb4680cda756bd32c7680dbfe2515ed3b5df9de0873164aacf0ceb8da51e7c0f9}
\pessHexLine{5ebc8f76701c601e6c080dfcde349ab2c7eac2a81b0c325a3d64fcedd67088ad77f51912b67622e3d3d58b23d2e3b3bb7a66ed14a5559701f95a3a78469e42a71e0b9024d25acdd01a189141fdd410a079063cf2b2487ebf064633c035347906bae3e48eef0410a5d265645b57b8601cac6103674f116ff360ccad6cc518defd3bcc9a71354ea0e3d845de732c1763cb873cb8c9564d416c6e634fd1a9bd3d62}
\pessHexLine{3c6307570444431cf0df0aac54df2c3db9948008afd9304e8ae73bf1a6cbe924cb11bfa920a531177651994bcc4ceff9380d36a94d50db11146bd04c257fcbdeb0ca9ab537656b8606ae84d2a3efd53655c4b8ab937623f9762b6a811d5236e626990956d318f6bdea7ca764ab64f7830aa5af9e7180f0a8ce798a8d3a2756b547953d64f4b1c2db8deb3a16b60f10a7bc4ba6dab724c2989a44493e18ac739c}
\pessHexLine{87ce93e8ddd4cf37bfd25f40a7f7f658c467c0190907bfec9f792b074eab2f16321a5774063a54e63375032710189099addfdb703e5c6d44c26e29e72889940d6044cc97eb4019a9dcd3262957906f0a4899e0806d6dd72027715686bbb19ce11cc4b74113a41314443ebb828835a750b200b32bb7c7b477b0ad1849028dd05061039d2704eeb173712de5506a38dde0473c8fec78f718271a60d951e1b31155}
\pessHexLine{6ad982a113b3afb0e9483882a762e0de5cfed9148b7625782c61b60eeaaa0abb133a0f4d9ec6a633063b1765dc2304ceb7fafcbb7ee43baebe71a60cb32244d83df6557df9f264baacf1703c80538d6f043a9f30d8cc9de70a1b3c56313f99376cf6b9e89b8a051d1c1da7a97c7c11e0f7b067a362ed35b65629bc80bdf1710e5ca9784a0aaf93373631bc868ada2c3d62ec10741baa416097fc7b264b187328}
\pessHexLine{c7f2829504fab9a6c37dd19260b2958c3953a2a6b3b40fa1eab2e678c237230f0cc7546a7ab387254874061d7682383e9def9d18ff3b884e7054f13ba7790e66658ee91ff267c29c265e316c1fde4caff9bc6f1508e8d5ee322f339b7b29f766524c5249ae5de41889e424e8da7ebb5d5f2dbc9015304eb52be8605837f4926b05e52e9549c616d9e14ca4a6fc770676e8c8f90032e1efd307535624af41a23e}
\pessHexLine{591ffcc05db26606b1f7569b96b3de5e1355c20e87654d361b338afa78f69b173bb34eec71163841a1b9d56045ff469ac4df33a667f8c001c4fd0952f5870937b29dba3515983d82aaac99eab1dcca166d3488801f9e0061ced63eaaa86537a442188f30a8bb72a6aaa2e9dc518717f5aa6aac88daecd3814a83823ca519508be63998382154cb47a9d73cee058fb142324416d04ca9b01857a9c0f5e8018df7}
\pessHexLine{8395d15567d915e3131c37a3c0029c51e0a4174f7e91c73f5598a837f84e37ad4d8dfeec4b07ebd7400bbfe161f7cccf0e413fef799195973ad132e767660a3c1a79d6735b833a73d92132ce2fc1beb67923edcffbe39739d44d753776ceab7227ca83793b4d3879b8c2fbda3cf0e865691428fbf9cd67223e80e22a068686bc2331d404872dbeed4ecde7df97a643601470a68d78591c3b783c65d83bde872a}
\pessHexLine{f8606281eaec9556aa445c48cc155188b94fa1969634b85e0ef988bb694a3d129232245e70c6b2c753a4b949a341cd330ad2c65a647e8f9c0162b7accb1d55a2a3ef7c4bdb77daca4d29455ab98083963037e611029b8b7928efa70e6fd749c3ba9e791e699744d84c26b0294a8c3b8f0e35951650acc5e8037b3471e0b3621ab993302e921e363c891acf7092ca8f2de47a1407b32da1bcdddc9024f7dedb97}
\pessHexLine{bf94e92d11d342c1dc4553904c7515a60da887262a9bdf01661f144306ad1ae2b222f723a18565513e7d3ec715671992d966f4884f0db25afb54ee0c7de0f065a664ce22b7a645a2c94a101768af8c494e64b20ddab8de3382cdbde5c27007483e5463ad420c0c35d234adb1fd4243e2ec24e4fc0494a4ece0924b1ae9114f0937268119e3eda705d0fee656a8fdbe3aa1cd450338c0d466a737bf5e57e3bd06}
\pessHexLine{abb36061db18c4a1771396edd18662084c322f6aa19ef1a2735b3947278b5052cb196c9ea6e693173c879a4a6cb7590b9a5f0baa58a8e9b3c859f18e1f5f07451e1b47d039602b5fb0e62761ed23090a92999b100ab29b5e6938a69faa56745428d1c70c9616c0d6548aa884426a26918d45d24635cc20d548cc7106fbb08fb413532f3e4ddc8c4e1a96bf0a9d57580be309a451f1f91b85cc5ea5b29b405892}
\pessHexLine{f9d5207bf5483aa5fc514d17b14900c9870f8900c581e6ae125915d389a59cef58884196837a6fcf52052482dd8f6525acccc520d9fbdd2f0b6b6a496efb11206527a20b4c9aa2be3d2c79df0cd840a29e8054fcb61543f459e8b24ac3dbbd48976b6923286eab1d54cc34244d0176daf023c9f837388977d6cb559a08229edb0e1d6e9d05a1568d7ca3c5bd5a6bd92e87752fdce6dfd13097b004239dca995f}
\pessHexLine{a03857484d3dfe1e38c523b0cfd057bf517cd280aac756d64f848e94e94ffecb88e4d580809654acb701cdd13c5a512ae80398ec952ef6eaf0a5dab2afd69a36e5480a40dbfd2581ddefb9544e7fea32893589f7794186926b137c4bf60137855ea51c44ceaa570e6267552e07b173197ca56754f08aa9cd34caed76ce456af3ed45e02678f5f71f7e81d140c6fd75a242f4f3df29327fb8a828a6be05c22cbe}
\pessHexLine{f8e27f7ffdb7800f2efbe72fcbade89b7f38e4979088bf155f6ca7bea88bafff0eff74785e725d94e3befbaedfcaa2fad28f5614e35ec9974bbcf72b3ebb111a7337fbe7988adaff3d26c07028babbe20f3bc39f9f1959fc234a0d1f74819ad4c77fa0c9696250b818f68a0b31d8795eb78ecf7ffe15bc6ce0aff8cbbf1bff82b3acf712efca8a5f7f9c2484256608bf946864267a8de3cde39caee0a79ebf0e}
\pessHexLine{26840104aa147fb0d73f71f285ea726736a2fbdb67fe83af8a3f504100fc1f504b0304140000000800000021004081f23780010000e30200001b0000004175646974526174696f6e616c5065737352617465732e6c65616e8591cd4a2c311085f7fd14e5b89901c903082a22b31014fcc1d545da4c52331d4caa9a24eded6170ebda67bc4f722b3d3d830aeaa649579dd4f94eca8596638673d27e9d5c52773a}
\pessHexLine{3b969f1b4c49ce982ab7555ca126f5909d5717ec3d9a7cde3b0e9fdb73af17d20e4193ad2a6e91863a943a8c757054c58e6a132c58ae003c66c83aae3027383e81c33f4f37f3fbfbc15bc591a66e05a746ca91db75bde08e6c3a826f85515bd789debb955b783c1217f8492db51fa62d3c9be73a165347abdf861519daedd047d12e398ef124f93ee8901ca0232f97603afdf7f60ed298d3cb4c2d1dd9b35139}
\pessHexLine{539ad6305d7604064e4ee51374360d2650b90997b464a867bb6900b989fc771ea3784eae5d4ac20b3b3e6875d401330a4f831c31c0666bf23a19ae9745586c131418f371c923cca02a79745fb20cdabdf51845d6d7ca92b0cff2a2175e0b83d15e99869d4129dd769c552a8ff4a80c53d68e5299b79ff339c40361df0a075a11090a6c74ff5accbfa0f36a788b7030d9358e61530045f01f504b030414000000}
\pessHexLine{0800000021004dc6b6a852020000080500001400000041756469745375626d697373696f6e2e6c65616e8d544d4f1b3110bdefaf18e00212180137245aa5512a552a129fea012167d69e242efe58d95e4884b8f6dcdfd85fd2f16613854a28bdecc1efcd9b379ee735ae0931c3c0a35d2493c46d5b3b939209be324be83ba117f7d958310cd692ca83b9092ebd8347166b869d43afabeaf868076ee82753a1d3}
\pessHexLine{f25388945a9b13300e9a1af29abc329420b439194d90670429338c51574513b06b23e08e91678a66622802da1458acb1b8485d0df96c22810d0a2d281b521b49c0d17115b849670e8a39e8cd81f1556cbd548e7d840ac052868c714a6ceefc02f61ef80c607c35babdddb80bc1ad4224274fe4c9e136c6e956c6196ea7d49b94afc69b4c839aac413f9a2b4a4928f48aacc5cc85dbb839a24f93109dac43ebf5}
\pessHexLine{56695eb429866413438db5b1262f3e2cdaf04f5dbd4ce81a4bf183215588ac8f71214fe5d926e7fa6630bcbc9a710e79995f5acd4b118eb0acb418994674dbe83d4d72de421bd9cc87ae87ab1985b29c12d9cc30d17fb0a798493210bb8b7fa73f0c5e45e21a5be29843bc8ba89e48ff08f12935a84844e2e13569f9b23a92a8359b4d941e598957d4a79183bace65175480d65b26c2fefe9f5fbf8181917f3e}
\pessHexLine{1013e3f5e79e7920d02f607fd27a5070f1893f0eb39af12be360b96f7e12401eacd4809f4f0c2fa318b9e7ee65ff4ed37a4dd067115e97e26fbb5d59792ffc801314136af387d09be858650e9c97193aeeba653fc2dec39817d5d03c1fc2786831752b146a168c223eba6e4316a924f591d3e2331a9f8ade5ae7bdf97b4ff3867d905efe34e015e76fa5f93fd6c3b4bb03b7b3bb02cee1b51864c25f504b0304}
\pessHexLine{1400000008000000210070faedfdf16d0000e65f01002000000046494e4954455f4142454c49414e5f564552494649434154494f4e2e6a736f6eacbdd99223c99525f83e5f11c2a7191176a4ee4bf753303293e430a3180c4f164b7aaa2545d70890ee8e28383c97ee9f9f730c70c76a8001eeb524930e355335d5bb9ca37af5defff37fbd79f3bb655a7c6ecbdffdf737bf7b779f6e7f7b983dbcfd7e763f5b}
\pessHexLine{b677b9ddced2fd9fefbedeb6bb76bf4ccbd9fcfe77bfe733b72dddf3891ff09f6ffeef9fdbe2013fbd316fb57d2b7eff262dee9cf96fe92b9efb6f352d7e99dd2bf3d6f19732bfbb9b2ddfb4ec4aead9ab285ac8d57615b5b74ad5508330dd862e544ebdfcfecda786ae1edaffb3eaf62e2dbfdcce327bb62e096183b52d49df4416114f79dd4a10323569f097249d8febf1ce4bbafde96e5e1f6fdbc34f18c5}
\pessHexLine{d7d96dab3ff5c5fceea787f9e3a234bcd3c438344ebfcef0e7f45867cb07fcf9ffc3dff0d78fdfdddcec4ecc77bf96f6f0f0b6a4fbd26e6f87d941ebaf8bf9d7f6ebf2f76fdedfa6878719fa7d5bbecc67a5fdfecddf1ee7cbb7e8eebefeafffbc1f7ddf7291ee1ffa7c71f75366d3d778e5ec9e4bd47e7a78bc7b8dd77d4d78d9cfe9f635de55e6b7b7334acf4f78554e79763b5bfef6a217df240aec026f5e}
\pessHexLine{2c5a59fef4f911fdbcca1bfb6dfafc1962f37a6f7e3f6fbdcfca0cda85a9f89216a92cdbe2a73cfb27de3ffbb9bde2cb37ffe5a7b658cc172f7af5bf3ddeb5c5acdc0caaf396d333eb33cccccbdffc01eafeb818eccddbdb84bffd34e8c32ba8d7f69b6b2bf38af1dece7f69af32defa2423bfb4d9e72fcb9feea1bfe976f6bf5b7dd5b7bf9ee4fdfd7e461bf3967f9b71a4c304fff4bfdb62fe2aef7d80bb68}
\pessHexLine{3fa5e58b5ef629ddff0b1fbf27652f93dc44bdda968545fb3c7b80d63d3ce9f52bbfbffd4c057c0563beeb885f5116f65ebc60c39f12feff6ef319abf13fbcc2dcbcbbff0c27fc363fce6e2b6cddeb4dfade8b1f526faff7d6325b94c7d9f2a745ebb3fbf6b279f8619e30c0f7f387e5dbfba18fd798dcd54b6fa8766f6f877f7fb9321f79e71a4abc868df8235efb30bcf7558460fdd6ef7e6de57125c78ff7}
\pessHexLine{3f1184fef6faaf7dc559d8bcb840205e0854064bb99ad795017e8d89fd94eaecd71f07540a177437ff9910880ce0656f6da9ce1f691ed3ede3ab0d75fdd2974fe5fb95be3f39dee5acfcab2d7f7a5cadd96bbef9e1b1941703d4c77c377b7818a4b3adf8ccabbdf0ebfcf6b7fbf91d30c24faffeee36700058ea612a2e78ebefc0c9fed740d6fed516f78d43fb7a9b7edbb0b5c172d537322ae1de00eddd025a}
\pessHexLine{53c91ede90f391eabd415f44d96fd6acf07fbc318afcf42bdae5dbf6a63e026e1408e69be5973687137cf8cffbbf0c9dbd5975f6e62b86883e407c57dd3cbdf07877eb6edefee7fdeaf1d9fde737c709f7bbc56cf9e5ae41e42e69fb8f595d7e39ffc0aef44d6e3fbcfd6142f32dce31a5f58a886f3d35eda1dbf62b68e2f9b6dfce3ecf961f17f3cf8b7477bef58a929e6fb78b97ceb7dff8fba96d9f9dc2d4}
\pessHexLine{07267fe3964b9fda78a264ed7195c90fdc4d5af56d3036b5f5651d6c53daf3cd3f3e9bc5f36d0707ba1ad2c4c6ebe57c98d8fcc9394f694e4675d1c46c93b009ad571e784ac39533b901493edf7ab2506d41a0098d9f5dd1f9b66bb836b9e1052abc8d87cfb7fec77c51df95d137ffedd3bbf71f3ee287045d7cb7e2cc254d6bfe7efea52d2014df63126723b3bdf3c0e98fdc69fae7da467465a7d94a4d4e49}
\pessHexLine{d16ef395d69e6ff8f14b7a68df0edb3e13beeb50daff347b58ce170322f9c7ecbece7fa11b42d3936dbe5b0c7a76b2cdf7a9e00f0f53da1c9a9083967f4ab73fb7d32ffb8449007bf9ed64a39b9616e5cbdaf99f6cf9e3808c77ba1c30dfbb3ffff1389079faf5f06b56bfdc7e9e0fcf7182e70fb37de95a35a25c2f1f6ba387c25f0f1bd051ac87ffe715593b68f387d97d5afcf66487fe3050f0c346f339a9}
\pessHexLine{ce7bfee3f1ebe8cf2b20b338f8fd7d5a2c7e7b3f5f1cf63ebcf10fb3e57777b9d5a3dfb0858ad6fee026f576aa197f872f28c71a415acb12fddd70e6467f9fff7afaf7c7fab98dfefaed6c304b6957b6d62d16ed79657f48bf1c6df01e4bb0c45f0677f675be581e6df51d8670f487efd3ddecf6b7133fbd07205f2e1ecb5191da343b62e99f5b7c4c8be56cf4f9e75fdf7f49b3334d6e96edebf1160b3085b2}
\pessHexLine{fcee1eb6eab8582cda93d01eb5bf07ad0ec1fbbac96abadf3d2ee7776979f425ab16109b7790d1a3fabad5e60f8bd9f1b5796e31265ceb06f35f4ffdf6eeebd7765f475bece3ebdd1f7f2bb747ccd0d3cf034f189fa1136bb16af0d7451d8cc9991918a0d4e2e4409fd66cb4c13f86038676641e864ffc98468cc9f0eba75647c4ffdb76ffb0d1d03fcc26b41817be83a61fbffc36b0f9f32d8f9bafdd664727}
\pessHexLine{70afc9f1f5de6db4b15713def8ed8cbb53671b3d608dce36fbeebefe38ffee882cef359b38c1dfcf725b3c9c6b345ffc9216e7bafcfef1f6dc221db3debb2d3ecc7e5d3e2ecead222c610238383f7282b2c59cd47cc23251c5a6ce1bdbfe15f276db26346ce7a6ee531b0e6dcff6baa23253c738b43ea6d0bbcd7e4c5fcf7dc48f80f4c79b8c6afb3fbe00dd1c9df4d556c9119eb0f52b1c599f1d99dbef67bf}
\pessHexLine{b6fac37cfeaf23786af8ed43bb9b1fc110ebde4680dafad7ef56dbc9c726f68f6d0e7903763dd1e64fe9e1cb87f9ddfef6d5f0dbc0608e10d1d58ff7cbf6b92d9e677bac01fdf24df9d2b81978d066b5bf7812a6ac9a7c0b873d1bfbf187595f1e9398d5af37c3ab8fa9e7d66ecf30c7070d3ea0cf3370f903d76fd89338f1d3008a0f7fe706695a10828ecdcfbac91a6e9e6bb60652377350a2c3055bd18fef}
\pessHexLine{6fd3e71fd3e7811d8e34f953aae9ee98e55cfdfce7fbda7e1d838cab2627f6f40e5a8d9195ed364f6bf070b2d5c11edf568bd1cdaead36c39cfc71fc1d6b4d386a1ed62d0612f9a9f5db11c3b86af63fdb627eaad17328c5b3021fb6597dcfc0fa462473bbc9f8afcf8cf5f867ad5abdbf9d7dfd7a4cc39e7e3fbe9dbddde4af5f1b484e3d3dd64ff3f972f4c771aef7dc60589f13c2b26e877f9cf8f5bf1e13}
\pessHexLine{98044632da62395fa423a077603ae97680d6c771ffc7c5ecaed1e28eff7274199e7ffd6176ead79b593bc2573e3e85993d0cab7cbf5ccc0f11cfdf1ed3fdf2f16e670fe3e850360dcffcfcef8d5b38271b8dedd5ed34dadad738d96694b26c37fac77cf1af87afc764e8a9d55720af5f6760872700cbbaedb0a1716668ef9fa2fddeaf0e7beff7ce5b76db0e56fe5d29e71b8d79e575abef189636fae30056ce}
\pessHexLine{7ede1a5f8c6c9d6fb71c7518ebdfd7eee0d4989ece529ee7eb4c430ee7e40b4f1e881c36fcdbf73f9e6e70f3052063b4c9ca309cf2e4bb2dd7ab78a6d56adece343a23094fada68d6bc43fae1b916a8f6c81ef34a31f1d31f44f4d866de7938a7f62453ecd570791dcdd1edf32dd6b7c76d8c30a9f51e7d5fc9c6b441cf2e1b8df5e3759c3a711a446f6b5da6b3ef2d340e06fd767c2477eff653074478e479f}
\pessHexLine{7e7fff14757baacdc6a11fb5e0bb4d4ebce819c19c68337aa0bbdb60dcffa3c9916391bd9f4670d0a6c188c46e1a9c42399b5627bee3c44f3ce3fa81b1b9c73cd8faf791f3834f1cf729acb8b2104427f7c7f61e56a07564a37bf5e3b8ee3c21de1949c1c8afc717ed66f6f9be557ed7899fc666ec66be382e98fca1d513fbf250ce55c8fd1f0047c73ffba9d5b733c08565f932de626c4be0b9c15f17f5f8b2}
\pessHexLine{3eb7f8d8daede906231b0bcf0d9eb7390f97f7c79407dc538f53becdcf2353fddc606dbace36a0697a5c9ee869251507bf0fc7bccfe07344d8771b8d8d79b7d5d8c0775bdddcbcdb6ef184076f3f0f873df3fbe152c1ea04ed0786e91fc39bc71f1a5ab68a8797ab48c53fa4875d359dfadcabf4bea600b7fc1b40298c4e7dd95bd6db0e2f7bc90d28efed15aff876b658fef6f608adb9e879e0913ac4be5df1}
\pessHexLine{06ee207fbc8589db4799d73cfff6202662e25bf8cf9bafed1ab1fadb6366ccd8eceee0bc6be20b3eb5e7fb14573d7d84af4f7cf6e697f4f58ac7fe315bb4972c192dc7db61d712cdff6397845cf88a67f9bff24bf65ef392c10c2748073ce792573c2be33f1fefcb95e270fc456fdf6f5d3a7cbdb71e712097bf90db793fb687ab67edaff7edd526eef95d3fa4dff6e289ae7acd87c7dbe5ec7aebbafbb29768}
\pessHexLine{faee9b6e1ef3ea03af7ed50b14e5f2f53e42188f3fc05e3ee091dbb747cf55263ff4f65dfde77c76bf7cd1c397acd7b1d77c6c8bbbc7e5448dddbce008a01e7fe4e1edd8e1d19967d6067300c5aff48ef91013b19c3a5d87af18f6c897f3c5b5cf1f0b3ab8e8f9e92ef1f80b0624f1697dbdf0da97dcb43b349e95c9d378e9b40ddd5cfad0cd8cfb07c30742ad97fb2708271f9de4da376daf11a5e1b981195c}
\pessHexLine{f4c4c5b3c0872e15b3e1a10b45e32f6d8a69bf14b9eeb69f6e24f79e237fbb787417ccf5de8317a8e5de9317a8d2de93fbfb323b0f2d8629c0fc95b28ed17afbddcfa7c677e481bfccee2feae0c9177d9c9f0022479ebbf9b2172872f481cdedabc1075dd0fe309c66d203c31e57da8f4a38f3e8bfa7dbc709ed57f6f4bcbc3d3df06dfbbafcb25ac121e66eea03bf7e3dff6e5a8033fb1d3b4da74dffd0f4e9}
\pessHexLine{fbfe6d2f0e61fc89f38a74bc39c9c7fcfea4c91b7b700ab01879f6db59faccadfe4b9f9b02bb761efdfbfd6cb9b7557ab6f159db79f4a16b87f6f6c806f3d18756a4e0ed911dbf09cddf1e8d4cbfe8c1c9d332fa82914b0097bd64b2e88cbe61b2f1d87bc3a736e430b9620e6fda917898d30fe6d9e4899e6e6e3fa4c5e7d994b99b66aad6e6fea2c6d3edd45940f5d47095d2609a215eb5dd44214d7ce0e394}
\pessHexLine{d9fdb1dd3f4c90aa55b389e35d377edf16cb215dcad4073eb465aa6999ceb65f5ba1732cfe78f3c926e1f8632b677bedc3e719fcc80b56470dd73df5f6c3acd60998e8d4c3504370ac5faf7cc747262d79d9c32f1bc0cd63ef2f7cf8650338b8c23ce5d98bd0cadeb33fb4d42f7de62c911c7b6eb27d1c7b70ba871c7dc3b94d80b32ff890ca627ef1f353ce5ace3ffaf6f078f5d2375cbd089f8684422f7bf2}
\pessHexLine{7ac376d3feebb1dd97f39fce33a277b52ef662f1b6dafef97ed4193c13e987b71fdefdfdedea2e1926ed8fb37adf7e83927e7f3bfb7addb3ab6bb8b387d1f59ffcfcdbe3d755af7ad5a963cbe96f39b7aa13de747b4ab2ce3c7ff2cce4ccb3eb10fcbff6fed0ae7cc5c7d9cff3e5f582f1c2c93b75003fe5d11709f5ea0d2f10a2d50bae9afd3f7dba790e84f8f37d595c2340c33b86ab90d709d1d6f3a78f24}
\pessHexLine{27bce05a39e02b0e2eaa5cf2dcdbc3cba0173d7ecea39c7fc38b3ffdedfe25e58b1e6674f9d5cb7fb5f15a3d7c10d3f312513ef5ba974df2e6c52ffadee114f8f4b1f4a9c79f3fe62522f7ff8261bde4f9a7c3ec173c3a2095973c7f8dc5dd79c14b84e1532b8f8b05c1d8c1edbb4bdef0301ce55c0b65765f73ed7c6cdef01289d8bce54a337470eb68e273bb919017bee0c71fff7295df189e3b7e2b66e2d3}
\pessHexLine{d7ac169fbbca460f0f32abfabb53fcf8d4d37ffdb92dfaed6e50ff858fbe3d922768e22b5ef2e4753ace676f1ef392b70dae9bb1bfdf97c360e289cffe07b704f7b3925cf0eccd327d9efac94394d42a7b225ff1ae94c73bb081657b66264f0748c35b5feda58b13813217bf6de54d3f3e3e7ca9f35fee5fe9ad4f1bd4af359103ce7fcd495cdde8b9c4229c7fe56b0e8fefbad4a94c7beb8425f9dbf73fbe3d}
\pessHexLine{762be57ceb4b8c069ffb90965fda5d3a11ab30fe00c3f33eb5835be4d39e1d82818ea4241b7ffae4d6d9d1b64f216d2777748f3f79e476fcd4675edeebdb173c7ae1faaf9fbea2c30b3b3a172db4d7fcf042e4b9b6eb1df8d3dbc3c79fbc62c1d64ffed086ac70d7747a456fff366748d7150f0eca76cd73d72cda16bfb8f0b18b04eaf9a90b1475f799c978f4c8a3574ce68f69767b5a50febe9cdd0e89fe9e}
\pessHexLine{79f699b0f4e1814d9cd2592ab16a7f788575bfc9f760d8a37879abc55ae74ec5e58db47e7b98636dc2431fd36c31e991337e69bbf17027e56c7cccf0042cdfd339dfb4a9e60343a2a153c782475a3eed6a6f41882b1e1e82e6af7ac3b023fef6c4b6f2f8432702188787a0e5b3fab89535629361fde14b52d6fdeebfbff93fabd4ea4f1953bf194944fef6a938582f4986626bcdaafada8ad42e292364ef85c5}
\pessHexLine{bb42078a8bb6f6849f6309ce65e66c1736c5e2ac087628dd35a1c3d5773ef59a838bc5ca5eadd5a66b139bd13545d59ceb3efae46bc8a29bd67488ae94184276d5666b8a08b5ab78bad7bde4fd4f9dea245b0bc9b4a09ab139d62a75684d7a9d72c94579a1b26cc1f6a8552ead87249aea31c4e0a3cb5e4eea7495c6f1b9cfd044eab53b1973f3b96ae38c11565b27ad8816df169de8f82e577a2d3a752baad5}
\pessHexLine{a5cb9e4b8fce9eeb73bb78d45397451b11ab335a94acb098da761f4a4d25a66a7c1052341355b2cd498f4fcb362b1b7bae5d17f41cd3b92e0fb2c13ff72c8bc774391b8dc3dca1b3ea727652fa5cb0940ab3d85cd42d5993658f4a40d832fee994f2015310cef7bc4a29ffdc6184cc486f6c8770a4280cde07f1ed2e424a24d64d7653740c56f0dba2b2cd2709f16d556141206ca73bdcce4bbf5950e574aa3a}
\pessHexLine{59a1ab6a45410b1214a104e97aebd6fb906c8c4268a3bb1035a99ea5c67208dd7df3be9eee725d6feda9336b95335006a572cfd1c82015c543fbaea5c3278ad0ac32d645d99b6eb567955ba68e76abaa96fe74677b15859ebfd096169c902d8ad27cb7cd14a512e6d4569f5c8b21b9e28457859f29f04f6dad6c1867733026a29fee74abacce5387c96b614ac104f6ee5cadca189d6dc5e7425fbc0a3aa71095}
\pessHexLine{c9cee00361ad5cc3df8d95b966e86528533adc1470795613693b5ea8636a294072b5ac3928998d96d2945052aa0943815a98962044902e4593a8a39455a63ca5d77de18959e69095965aa708a915583a5fbc925548ebb480b10dd62b181d9723e4c841805bee58552352eb694a9feb42404f12d4f059027ad90dad8cc47b1b8d9a50f8fa08a5af09b6d06aa8ab6d5871a75d8009543048f001254ee971d7b4ab}
\pessHexLine{96b5ea30765243fc7b105544746ba0e742730c490ba77a4fa1610e644f11df684db5c1259f9a38dde37eadb5a75e1da4d6970a63675baed5d90cf573bac3189a02672261e90294a3355f5a892658db45b119cec0f0eb27f57ab76dec844ac616a819ec4e873608f8ada694855c79119def3ea181e8b013b6a96c9df2508f2a25f4c9624d4ff7b853d6eab94bd7bad71ac6b444d1958bd0d3223dad51a9545759}
\pessHexLine{4d57364386e0760cdc992e29c76c5bc4879e139fc3a268cf0a0a470235415fb0e52a651120ad5d05589c84ef024a100ece2a654ba1765695aa436805e68b1fddcef4bb53a6f0a9cf06d553da196b8cc1c2a5a2b374d6c38a8600fd41cf2e25673010154bcc98dda893ce41c06fe7a0cff8924d61888dd94b5a1958f6522385b378780a0bb090a3723dc3bcc361403c73b2122eccc12243bca050906a58287bc6}
\pessHexLine{0a6d5597d858039935941dfa983d16124ae9122495488cd8c806133bac0ea637c664bca84da34d8f400722635927f4f854a26283817a0bb504efa574d200fa640c003a69ab70709256577c99362ac065c200c2e445ab83933559086d0b13fa7c2e42f56c83f0820ec39a2474a2660fdf543260172612c00063a9aed86e9d881e2e1aaa91802fbb8842379d4a3f3bb37bc532362204c9975eaa0cef110b0c8c6c}
\pessHexLine{e8c040460cfc081cb93402200ca6d1045592ed4575d9ba562965e01231a5df3da9b5a160364d6fc2e25389310186aa6c5041d9a4f070a13903f600613a551b66c0b968e14331ed32f733e6f6a970d6b35ec24d24d8a1aaac76dd79d5812c532d0d2f0f35a45674eb2dc6261d0c1556204b38da66438e1df0c09ceb6d53fb63e335230cbb8c0e90311638e30eca606aae44cfb539fe539546bf190dac9d05c8aa}
\pessHexLine{d534ad8ad61e36e974970788bdf602e6211af0b92f2a53e7002b536c513b01890aca7418feea800ab442d732090b48e92dcc45d6677adb2ac4f6d4636d820ea305e1831452e66261e78aabc267c011b096660b1c6a7696001a5001ba1b81a3156c05d4e44c8f9baa5a1bf09334fd81ae1a6e0aaba760d0bd831a347ca24c1efa518c86e0547830b814205a88728796243892339ff854e8f39977c1ca60497c83}
\pessHexLine{556ea27beb32e42fa40c7a501b1d54a2aa0b2b1d0c7048b03bdd28ac9f95189a76937a3bc45a356aa028292a0407604f5901bb0a970cc533f0da80450eb3ad9489a1e7244b94347810e162ac8a2d4dea767721bdf4ce0b975b051182a7ecb078e03fd15266220c8024fba175d5ad65c048806cd960c89b27463b635c37e55d36d61c263b3ad31ce013bca2cf1a0e13a859836dca269c83b503735574ffd1585f}
\pessHexLine{42d31ed0b3b8e239d1071d8ed788d990f75a6054400c0a9132e108c6de12341484c87b600fb82d604c5af6d4053453800201e2450ca78b76bacfbd42331b914d008ecaaa047d867c3603f383ef0a15a6af02f860ae1b78afc667c2ae022b63f55507d515c0f1c59ff9d243e981c8978eb554c0e2021c1e9ec21bf4a68005e01c2ddc228c77042a825505cd864e426761f72d2cef31ca7558f2660bd5c184992e}
\pessHexLine{7d32004f1526393b2076d8321818036609ca877e80cda11740ee2d828149256dd152c16b9eee6ba76ece06310378786f1b082b7c42960546b5430392d5f08a45601ae18753efcd5a03770d48ad7c85b069987d48f6993e57f06aa38b3a12ce959884e87046403b4a869ebcc47441cf81fc63f50260cada44041993c2979adcc0c4443e339bdb157c364e0376d97bd1a11b25e4a2e13d2c9d03dc644baa3a0d03}
\pessHexLine{20ba0b0676176ea5407bd0b0a90a93574433a7bbdc73c1857b2c7016d03c98b9a44057c184413c60785696157c4784e09302d5a1450278836b01390170369bce585afe143997c0623678575b059ec17409982a1b74f45d72efca0051416a6a01ef5711b61682054807984ad2be51834db19e6f768a166d6412c30aad130a8b2c008b3163d597aebdf1d0fc0cebe1630703018f4a1a4caa838c671dba063205ed}
\pessHexLine{1aed685df9680398e03e819e45d5b49db6030345b8a5e273874e19dda0cd0eff221ba44593118b983a6039487810218f76b43eabdc4c1d7834204f8d989f9e648c8083d5c3c3808d7ad3ab00814c80c312ac260b387f8007038f5c3b5c5393f25c477b401becba280898c18251f89bf5a18704d829a1c819880114d009a33bbe1f2ec23ad98207d280416921f7d1ee56859cb6bd6b35864ba1200b4e3967c08a}
\pessHexLine{8a1742552c62c42fb5c29d65b859e0228027e870f0f08e3e10138ff6f3540d6a8b91c5ac20111ae621842482171ed04ceb2843e47e8a945835e5bd433b2b045d9fcef8c60c4f547b18ed69a7a4d466bd0237804d8553e9d9e26d4e585847df23240f0eb480e7820403d90341d34efa028fd61a06434554a3ddadeb526d9c28c081269b4ef8aec6ed925a928f004078bff02e47813f35342ac624c05dc05ad8cb}
\pessHexLine{6e93b7b9fae7ef5a65d1ff34eca4bfbf9def48b907da86cf2cae55f00307fd15097e5900286b00f5e40055a3a8a583a98468e8e2c0fe72b512300168f6a98fc7af0fcb454b77df3031df373b59a8370e1a56c1a762abb31af83e4409f0c8fe3cec5105f30091041c71409d0d0e0c4004fe474bf04d85ee5d1eed6b5fc20d14103802e620a0bb1860fa30600bedad1aaaa6e03801a29314a1262ff04320209090}
\pessHexLine{c9d8b778c75e3f47aa7c6d3e0d93210d1413df97848c4d812a072c8c88fc92aac047b863e0b38111cc404622185b81e665068250235deed50cdbd8a69aa1c1d0565055b0185037d5210320cb900991316730f50ad000744b2b38515760d70bc09ec2c26dccfa5e778715c8b6001d3c12e85c8a05de10429844e982d628c287882c8d47832493d65572e33cf000019a0dbe23831e919363f5cc3606a44507c78f}
\pessHexLine{6f85b1d2b0f2986038c364bd81550487750a041d40cf5ba0820c150ff82f0d36981b873a8d74b9531d6da3d41260101e168bd461cda5e7d94a8552018ad80eb7a215d4ddca00ef85250eb6d087613cb92538e870bab375adb50dc8011ed515f3d3b0f840c2020800a2ae3cdca36a4000bde207172ac405f20b08dbe0d0803ee0bcc1914724f4b972dbc65912e31a514526abc184c11883790228828282c7154d}
\pessHexLine{89af3cef92398292c206e3c30c1c2be6600389f7fad9af03b7593209ddd284013cd082152fa038d262dd2cb73bab4e41124b560fa607c89824608f2db0c1ca10cb8ef477b4aadce6232d3e899b075001ac4cae51828b93c561094144aae18e598581c144d80104046f2350b1eb70d9f56ca7cf798b37db63993b71ad8268032226230cc0a182aa434d1a3022e641740812bc590de020020899d80d33ebb58979}
\pessHexLine{accb9d8a775bc605d367798805aa0f8e04774c0fde9b8183030176dd81cc442038c057d3793e09da9844071f52e078a77b5bd7cfdb4c67e2c67ecb3cf483c479a02c0be75941fab58401c80aee96fbb811b4ad47700b97b4075125aec3d29fee6dc8d6bbd13a104cac16709530b1e98a214312bb71cef9923d37556046804b7b90b06dc524b837076b5e8855b33ad9d72687f0d6861fecbc75d6c14500540396}
\pessHexLine{8014c38e7932fc2e00e6609c13cfa7e03cc0bead97d12ba544c9f0b86a5454762b056ebaf3a00be85043fc4454c0a8110c95270b707ad67403775d685d226848ea20153ee0d3213cf862e9e47877077507376008f6301134c0e50074150c1e7e263bd102e4c85898021e7e4410530d864e736d323b859bb460afe37db28ae1c6c74a19602761176130f0af1eba05ec802f8384ca006ee6c020d0088027428092}
\pessHexLine{d18015127ec28287b83edecdaaa2e116ab4f3c00463f8023c024967b6039430de01a80e9336c0ac830372d3450125616b0ae47951d58b0b4e25c47db57a637072810ef9e0b6835e413130681e76682863e83b32843a48c958501284602fa9b68c8410c001bec778ae73adddf8982d769122c026b80c58323b2ad61ba426ab0a3c0c3dd2517c1d6b881c9731bd21f1859d83c009d64ed787fcfc51b372b475865}
\pessHexLine{bc05d5f0018e3bb542ee5ce19092095d38580c0d19355962feb4680a7c044214819c21a171425f43d4f6a643ef8d82dce768a1621126d3c20c2a07bc8745f290419e45a1237c2550b3c8ca19e022fc0e32559b9cd0216f5b6c206d00ab94162cc72752000f5e2100c40064e11a74832481773bd7b80fd3892aa4ef102ed85170857242c9f7ea5c6edc0131be82038a801e3600f843e18b331dc84036fc9b8631}
\pessHexLine{e50ea69006eedd81f7838f2b913ca09ad02774eea06ae6462fe04dc17d53d044093069309d70dd5219f800a7234f8d81dff155c30aa604b0de3dc872005435b59def732f78034bd6951eb8365867f4047db6626295e3c98dd7c0c0521be88697105bd83a50b01ab969d4c824c63adcabe8b9f143304f11d044481e0783f4e2dde07599e7a43100cc7a48bf059e003682a640496b84510d02ac15ca544ef7b755}
\pessHexLine{1f741b2df1d0cbc36ac1223709185da1df302585e106d18395f7ee136c9a35e813f4b9c3036a9312b95f3edbe3fa7ee7164316c90a40bc1e402601df9b2942985c4dd2986168269c2dfe559272c107a59ec05e80a2522d2afbb3fded3a76803fd039e81ba4c0456df176af422f0d0c22d1cc605df13b77fc20931a781adc1cdc1946075023d933ddcd7fddf820817796dc3d903be9aab78527b0b06f1d2e1e60}
\pessHexLine{4c8023cb9a6400d5e3d687c70775c7b37ff88e5acef6b48af9db1c3455182d98ab1ce084b4f33d7988001c0ecca501ed8771358c632a40cf3dc313f16801de430080d3c69eee6f273c43e16963adcf12462af23000c4111307b503bb05fed405a810444f802c882e3ab7d90377c0213961dcef6dd77cdd3ac7afdd812b42360a668d5401ab141c01601c0e44a380a2159d3d194bcca6c80a8bee95c17fafe274}
\pessHexLine{67ab0ab29bce14fc32848b8221e1c7650798aeb0dc800dc11af0aac6c013d5ad01541120ca5010659518ceb4c6cde66e3dda8d8c4091a49115a2559c4c402b1a42a6831134d83d69104bc9ed0cb085e26ccb1e8e0e003000472b3946618f57b7dd6878ccf02cde00d4368fa5d370869e04ceeaa054b5c911f8e2fdf82cc80d0f5f00d58a8608971aa43adde9a656ee06e0561f6091aac60c8908d20f2f011b0a}
\pessHexLine{93ed4355510362c2fbc037c1ef183094d403541c920b28002671465c9e2cf5c6a2080d7a5f2c0f1925a86402114886b6a5332601ee3d73771d541d56463328c5a95481df74b7a1953393fa54c777e36961194a1910572a444602ec4fb54e10d323a4c41712bf0a26a9684361421b308501d87601ee7fa4bbedaac05bf18a3cdb852b0587025c8ae82cda2142b210a855054f085004706fb96d0ae2171a6827a3}
\pessHexLine{eb94aba19feaebb9f8c666bb4379603a01c3515c8bc025dc8c50819d82a26768ba0bc6c37ec203c2440232a58455c40707a1931ad1bc83d2c19b7dfaa460a34c80f4859ec0a214f75f7516cd838bc39d811e2905245a60de2a08a561109fad15080d7e414eecef104660d02932a442291b78ccca28078537e243a1d80284391018829e670d4d15caa62c18c45831dfd14fecf82951d0d62eb4968661b4785147}
\pessHexLine{57a616296b758c767570ea503fed196ce600aea12b11b6a0639141920471fdc47e77697bd58dbca561dc1d061ba42f0701ee132583c10aa10cf022e3660c201a2c42502253f30d379dac9ad2e98efa9333d3fcc3f8570ffb0f98241bbca083d9069880bf67b49d60b40d433d3408bbcd0500c473175185491deefa8c06cf13b9b30a2c06380da01029a9f8636d0c8d48b5390d3841caa4c124146408b3dac140}
\pessHexLine{3acc7f9dd2e56e15eacdd70295a54ac1611898c22bb548025c143309075ce03919aa10c1e541d7c0a260e0610a0214d8f4daf2b4ae79dd786315180f65c0749323bf8dd09f6ae0e3e1ec61512390365405624d338f35b00c810306e1667913f0d3d3ba5c55c8dec00d3806200d17e1b4608b02380c03202044f059f05ac0f82e571879d02670463027e08c86552d1ab84a4ffacea77adb9b73df26b889659c2b}
\pessHexLine{02862e938b1201d79c870d3be01ad806a8a4645c68e56e3db878069f0360166dd2ba1e890bc53a328897ca623acc4f8739ac06dea9f5e12c3f2aeede75eeb0a70cbf120083520e21d26cba49f3bbaa05be31bde06e4981a6105b71c71988a4923b06c02ad330038d4a15c9919b81d1e48e826a85e175f8eba40f5d5716df0a8e2204f78c0cc5f8339062e141d8e0572afd7580ef86e05488b26c60b002338f09}
\pessHexLine{01f2f3f010d33ef3f17663fe80d1c03f196b2201d9807c0c3795b1a23982db4890a98ed5557565ed791ba055276bc90cc08f7a5287db3b513c65c1f455dfb82b1f41f325e09703d107cc5011003d140fc5a4dba1a9e3469c51a185505a06229bd2dfba86fa162b769d7b4c7062521765e0af9da51dafaa476003238a178cfe0578b750dee62ce99df3401206ee684a9f9b8aec1bed24fbf69e16086ec419a12a}
\pessHexLine{281aec293c0b4c2f10676ed502bbd2d7810b79c04a10388ba1c27ca832a9db9dfaee1b6b643ddea4c18635d829ac9a055580e21807f7e9258f209b0b853161005be0ae70f021c2990698e8a42619869d6af11b24962a0fc58187c04c199b508ad7a9405281ad1dbeda733b4008a7417b145c0e545a0097c50c8700ba30b5e7757ed34d5c6a0a42122047a08124acce0a936b25baf73c1f8208191965338c9b8f}
\pessHexLine{09c8c28980bfa24bf87a31b5db2dcc09154c0c0637992719c51b6824cf75a5924201247a1825b83358bda633fad6ca769eb2f4cea3b23a49aa3eb57fb65d3c98a13d40af3edb92a1a5dc61295d79f856e9ade56d915c344352e00c44d2b628c018cf50e7969b0c93e67715ef77646d6d07ec548e7737dc10f202d5714e09eb0175b1f0c052ce768bd906bee1be9dc83dbb8ef5b7f0796a72dfdb701b963e890a}
\pessHexLine{9b07d7924c48a4e7dc40c3dccb148be6dd2860d6e4c0a083aff84f40387863385a89859864a07e4c5fb70ea28967a12700d140473d2a1e6fc42a195d250a05aa85c1854b95cb10fc24e10754d7981881bf4cea7031db74a803bcb191800f6079783758334f3160ae607b21c21942a6e04b43480d7a02d6648b0fc3fe0fe88e3ca5acdbc8be82f4038728004bf0c0046317aba8849adc962820103ed69c825116}
\pessHexLine{5802da591ce06e05d586c9c03c9fe8e61f5fe6b76d77772207689f053610a0579d7b13c68746e18795ef00031e32048d6f1d3e565aa8601468a63095f0b1239dad427df603df32260c74af02280bde4f6b904b92d9ce6d4d6efc70cf038bc75b5c8d17bfa02300441e7a184084dda9bed6e512376b258b9596ac4b4618d3e8a08ab10718fa068b0b4492181ccb5dace421fab0862a2b1e4b142b7c70fa785fc3}
\pessHexLine{95c31fe6f37f6d9d03b72188de906660e27a4ef0552600ff00b443cb32cfdfd00f04c047468b0738700f586660f91228e8899e3eb4bbf9d65914b1be5316a25cb04292b6db705b2e75907f2bac9016701a5e4459104d509581a7abec61d7a4cd633dad5669ef289d378360871cb7e3ace35968ed1df026dad219646f3b9c13c410bc5944109dc0b86c683fa0a3e56ee0c9bebefb39dd3eee866216ab87e81123}
\pessHexLine{65b21de01f50a601054410db0cd61305d78fa392a5390169379059d00474072638c27b9e0ba41ee9d13a087ee3b17371e076017357a2550ef40dc4b237554489064646407541b8e0a905f0a3eec1a618c7b6e05993fdc3fc6ee746210c206336c00921f190f754b8eb50e10601d115b44a02f4631d3b23f720f4d035f8c5210cbe7b6f46e47e08bcdc8ff8ae745ac13960f80a5991ad904180430181834d5a85}
\pessHexLine{4f69fc0a0546c70d55eb48cd8d37b05e418cec79fcf97ed93eb7c5a6ccd3668b05aca971679454853bc292110e019a646505a5c43c49ea9e50b02482ee1dea08ec0c56a9cad851dbba3b9e2c3cd5b0de404411bb2f10caa479e920652801802e8c5389a93b405029d500fe15a680311816ce0ebc2eeace7b69c77b5cc53b1d3dd8b352c03d272784d1293b6e6844066c9125891a432d9121041a3c0613581403}
\pessHexLine{4e8bc80e8e96f788cca90ebf9ddf6d1f7ba9042c9fbdd6c2c99e60f90079184e6f2184984e0fe62d0a3012e0b08542c07b06cc780455047450639c62d5d50fb3bedcf6d60c4581e385750289b790b2e88d62783e403d6cbbca9137e84201560246f50d98c8f232012f40307aed545f37c3246e03fb123220258482471289473edc211131a4ca333bf40d33a5c19f3cb83fb1028c339c38408b165ec81184bd75}
\pessHexLine{7d6eb05e5bbbfb0258168c173c1332e0c170b96b2281a59d842f4027127f60c4334c97458f3963d1a40270c27f8cacd907acd548e01163b5181559b2323cf54437c0cd5963044d328003b486fbf9f81c68ba81fd2a9938b79213fbb1c0a30ff401c39da0adbb40a55488bd667c60e126018f3d1b3e1234ba88ce4d0d80f568b95f0a06c7704f2fc1f8353059cff15c47aba4969b13c3500d641cee06f257bc83}
\pessHexLine{3b154960e9e0e862aad525cc5fe9355b655a0337d3b0235e5883b5cc7544d9d639021846b2afdd3c3c6821c9080b0994c1cd11382f18144c1314cd05a048b224c21e193d03f284630428207e076e3ed9e13ac8e3a0d3a822af7061fde0ba4389d256e72aef1b14deb766188de406454df070d5834680928652632d4d4be94f76ba3e005e557ddfe843e63d830a7ad72cba54d0e0580d4f26890800577d6110f1}
\pessHexLine{10a80ed6d53b503bac77e865085a1ed9b15805357e7f9b3eff983eaf0aab6d26360406f6686ef4bb5a3356b2f29a257d8d004a68bcde59c0f78ae3d54f5e4104cd6f3117ccfd5820e5aac33fc1fedfedec8d58e18ab5f0acdd0b205546cc06709fcea321a9838b15d6d1d199e3bb418c7250b91bb8c408b79be5a9cefecc9a30fbc110b6002000582570108008df3caf7d83646a807f789bc4684a86e967d04f}
\pessHexLine{6d34c3cb0283a419d98eb19eea70ecfeb360500e585d823581438d6019dce00e10da8e6ec18322be1b881054a039603ee35a2f123c1f1e5ae970becffd80ca06260ee74930c6dd51fa784c700d3cb497bcba0aec5a8aa90abac308775e3902a02adcc32e6a0c686ef7f89c06672ba058032629cfcbdbf00adce2017367c442c858549581007b024eb7460da70f2e06e72b900b68be4de27c9fbbf7adb59680ca}
\pessHexLine{ceead8886a61bf0a8446270bb5006377bcc3a50c9c1d5835195713bc0809531441529a3e293a231765e1bf45ab5643abc150790398b70fa08e9512eb80a7615c228c1ff086a56314be666ee4999446032b573d0e3af8c79dfbe43c92219ae8ca46e677102156077009fbda830c3d7a09c9e2256f7c390c8065a40df10b403f58eba9ded65870373700d457f24242f3c02e202831096da1d484318597524ccac5}
\pessHexLine{559323e513ee90feb6f36abdf53d9e5cbf55acfba7d66ff7b63e54e4d5dc1033ac4d0f1e2e98a1e79ed79ae04b80d8202930644e62c5800c23130780e2e62e878422fd54a72cc47aac4b2069ef87cd4ea314bc8413208e16440532aa1c6802f022c300c193097530e3217b55698ce049c656f1b91ece3391d86806b1d2906bc1180b62a7d580c3407d7855c7e0a37b803913d5b5040ac63dd8c2d41d3c15a6f0}
\pessHexLine{8ef4b892d121ae7a0f6340ca89361d7c46f40a568b419c4c8b9224fac50cf3aa0e30a9321a369df299413b808283849f1e7353db1d6ea97d0ecc22d33a20b4970d9ace9d1a871e436c0a00d50315264bfa97c8e4a11a064e11401232b69589e4785fcf71fe3ba20af3ef18b300806f07321e8306c10d3096b132c1496cddc03d7307cb1401542fe03d8ae0e181abfa749fef6f675fbf6ee35f0590c96c38243f}
\pessHexLine{581509b11319f83a678070d820512ba0389845056fe259096f52777a2a5ec977f1746f4792bb243dc47e578e1defd121a13fd81b2d0b5e076add30018c7ec444375ec72b155a02f8af35b790dcc90e87d25df7754f626049f0ee144d25fb84870ddadac08441d00c9d0d144fe640632e9d895a06d9abc12f0ce5267a3dd9e5a7f97c8be276c6a483d5114054789fd060c041f63c63ab02986aee3c07e6c53153}
\pessHexLine{2beffa81fe0e1bdbc050c1ca935d1d4653e3ed009eb087b0d5a200881ab0165e57c51202cb689ebcc32133770cc966a990cec4bdad64e030c782249ebb1bece8a13384afe10d82081781d99106a6859b4c1d62080709200c1550702689571f2d1485978e011019dd0a2f735a036f1ab3b36df6cab05c3e47efc0e56b123cf40c89996472a6f1320aab66752f11ae100c3f1aa02cee27a49c6910ce7ce17f3da6}
\pessHexLine{45e30a6e41fdc82374b81eb04f57386dc6331038379000e63681730809fe8fc7ccdcc8838642ca79dc84d93dd3df72be485b41358534cf784b462d121400faddbc658409fc78311ab6554746ca79a6ef49c5717f30e19b791614476ce710db996e8720a5dd383620fb60454ab0fbdd7b1ed879181b7417412b9c61dca8e22d302693488cf7f23229504738cf8a4747e81953ed35eef76c36277a0b9e5bcf80b4}
\pessHexLine{70abd233f843780507646570f0859051fe2f7400df1b21190ecc179ea2e17bad39d3cf8eb9f4ce026506513d3c18491e9325c0cf434660a58b054bc7ca58a03203f856c0e933348d4e3003678f053b3ef7f5c36cdb348761fb5c57e95a55112b816fe14620fead044c1ea0122db4480dce863bf2a20650eaa852c7e7b5337dddccda564ca52f0da62432d71723ff485a4040b2000185a3b398d80ea513b0fa92}
\pessHexLine{b729000a19ee98818a7db15a8ab1cee6787276cb93f9f2542e75c300956d4c3f9018a39924b8abd070b7984ee8170fc33273f1f0be97880adc1be43a9192b6e1906ec4503ea59fdbbed9b6b3841daea5dbc2486d47d150342120b59ceac66067e63601c805ef843706b7e14112e34f783fd1d870aedb9dce1a4c7ce25509970a9826c4c541522d40186410f24abee6c8990253d465ca902f9c09e078afc60e2f}
\pessHexLine{369dfd7be3d5d1ddef4b606439b7eeb265de84e2306c9305f03d8c0acc30acdb704339b42eab06f3044703a38135480c253ddde5d11bfd700330cb8c3ef5c3098cb55645552366af81559b0acc5601bb1b2449016e445ef89351e1a325008738dde5d66db7cdb1574fd60349f35e8132d07ca92995de418ebd2c700d245f41f23687849bc23ad42184969bf6300ce77b3c0884847458383a884602cfe66e5048}
\pessHexLine{b09f121458d0b248780178c30c92044603f708358c707b4274b46de97c97ac6af2f07527108abb678de784320056d009154d3b8e6fd4609aa616e12c648c8ea963727b0981bc38c12281309deef3ebd7c5fcd7d91d98d221d10648c05cc13083c532b761ecbcffeb4b908d298db40394883c86f065101c307b27a01e00e57023f5b4960c17d3f6979481e3404716a08c6917785c08742831dbd25505760fc565}
\pessHexLine{dc52720d0e9957c22a731958ac2956d79c5ed2f7f35b18215e79d8d441d8ba28ac81d5155612de3869d3982c81c97f72ef05ac114802fc2c35de3cc0d7e20f1514116403d8bb08d5cef43cec7fbd2b3bd7f03520918b39f13280055e344c64a0401261696009ba0433e3fe6256c950b6d177760c90f609102e94295d1e9c52a8e8985511020b2500acea46fb21ba4185c2631dfc772c648459875cf3201db027}
\pessHexLine{f2f634533ce878b2cfef168bf9d64e1b740d581ef307f303e0de01127d20fff50d300d3e98b75331b1a2c2320265d16628f02a5e0e77f6b4dcae8e1e8f64dc18aef582f059860c57ee0267022758f8d2ed108ecd5d0df0c664c0adb4c008b9f39c02a6059a76b2d3a78cd1473236453aaf10b92d52d1516c702309ba229a2898575ef76b6476bd36cdfc9d029c06641f4e0d38278f457cadfb3dd8e603dc6811}
\pessHexLine{f80388ac18b0306d033c77ad1d0811584d62044c4a67999ad443b001f8bd94b04e96d4678cd1ac7b5b6fbbedaca5867225d5a1ffd038c6764701a3c333621e6280151bdf8655ad056611da2b3b695e73156ed5d6d362f39419ef593fb7dc58750e2248979584e1562dbc0cb74f618741ea54e711a802b991a234988c8a7550b131125f0a6da674cb65dcfd5869a07f92293f6205d9e10dcde635f4b1097c3f4f}
\pessHexLine{cf3118509b40bc45d9013480d905c28369eae6b4271bcf55d702882f03f923bae5fd4d584158c386ff0437845dc83df6d6c0188bc14278987c66b428bd715723e409dd322ff5b3a6843e64866a1052c1c478cc77003b0384a764abcc2909f6ddc0f59a66ee53b0a9442bc50c1a6867277477f365d6b76f63481019ddaaad298069fb020cc27b3b195c95fba4bce3656005b1b6dc27ce025206420eafad2204f9}
\pessHexLine{74872bba73ec6483294779a9b3c4ceac13005b41240d2c6261251c43cc28aa1d568243d0f0385502ca54ac3aaff9e929fdaeaded560e27e5a10145d6c0148e22831b4a263a50802860543012a0a51174d239fad7a414235a2c8f722c38d8943e577aba75ac98a0a2581aee3874f8fed0842595928cc7664cb48747312061300d02a452b90c2d91180638bc99f499fbde243134a65a9bd12bdeac005a1d6027b8}
\pessHexLine{7a33b0e22a3b9ea2632943e001b86b9e39ad326faa74800839a9cffdf5647e45b02f1896c6142f959769240f4c5c46bfbc220ccfc66bab82993b0945a5e2560f303ec09a6d933adddda9ae5d09863c1aac1a233ba0efdee90ef25a1533a20222c0cc3b06e9312f003c4ec51c43c443503061a7459797278e258fa2f25b504dc09acadb58500fd87cc03d5580b8940505c3eb1d243731160b88b030d8d9c05787}
\pessHexLine{d2ce60cd617f7c7fd30a8636e3599920989a29b30d3838ccad1611889258cf716745b804c89e8dd03048313ac95ccdaa9c867bab9c47bb94012eb8f272290c5bd1109dce6b35b63be08f2e61755d02d78577c1c728184410930a885b75309a570afdc90eb76d9d303280eac0020c60aa3251233a8be0d2062fe47ae17d904ef8e6818bd6c6eb228cf481e53b03a13fcd576988993bea30d908401ccc19165227}
\pessHexLine{780895a482bc620179bdc640583c840a86de42117be6be0737c7a3e57d4a8941b6495d1f0a0fcc58876446004a17c0a96586b3549591fb49907ff26c392a665e65fa591095186d0312b40414e9b4c31eecfa3e7407b1851a00c5c2d63a882befb531b348e1d6382c3c6f3256262505ef4e8cd36adca974303dde13139eee71d0c7fd2ea36194b566b409862d45e061bf09045600b6803de8aee6a4b24c30bf40}
\pessHexLine{5b4048193ff37e850bf54c973c1dfbb07bf20073d313f45283be026789c46b921e248beaa2b463fe254c02ec93c50c2beb09c27289d6f300db9eb677eba3d5bdf36a0fd18f821bd4dccc94ce75ed652eb91b9802c5f4013c9e86332bf0e306f69c5753a82d407a719497304e7795c7682bfb180f5403f7246c85b96ed5c3f7e2fb0c549cdbf5cd46d8515e5428c33124b70c131a72a6edd8fa7d1ae433ddae53}
\pessHexLine{a06f96ce87e694049382dcd99618da4866d9f0599e76c50b70d8c84e93e241af6db969c1b02398f292c67afb6520d1fbd9ab1b5c71616a1ddec8844d0524c8aef0e8a6fa8ad9d5015aaa199ce219bddf3020d01f488e37c0b6ba8ff6f6fe4b62bdb5c37cd9ad341734b34f0d49b932fe2fc0330bf4e481721c832d4d6aa27727c1d15d4b92f10d06ce03b8d3b6f11e37071c3b3b3e4e285e280434ed10465bb8}
\pessHexLine{b769798f1ceb086803b4cacd01e5604fb5665489c3cc5a657975111f3fa9c3838f94f89626181318a2b16248f3d999c7b0186e7c806ed06a73afa20a8073d04e2195b25d7a782de746fb7c3ef3dbefd1617d98b11ab480b7e5a1530e9d449e37d834700408aae4658dcceba8f067bce4cb7803e1531e3b1d438fc7b39e7b22a32e99633841b363070857460f595315f7ecc0a079ad46052879e55e4c8f0e3817}
\pessHexLine{c63b963c760bfbb9bbc3d315c3eddd089fe1b3039caba0b1207406525f252966ea85b1281d18404119b300d3b44c7ea2a2e7a1f96887fbb91493a6da3ac53bac3d33517302458c21e6a4794f1890aec65c34f72923cf72a460a07ad20c34b2e96c477ba79a0c7517de1196003930c98a6a41f260b126cc1aaf9a99c48c20e0ccb9437c601f1446c7341dca8876aebb3d2403f009bf000a1743052082e5476761}
\pessHexLine{0834f04aebee23734a58f80f939df61010a93bd046e1d6812967bfeed8296366d01b80612721e75131c022c831569391eb02c8051f0bb605b3e21c7c071c05f34619ee7881c1d7737deecb26deea983119936a85e21db25001cbe056c1fb39860022c04872c33ee1181384d4dac81413985831dadf819673f326115b63166182b9fdd6984eb13a8060887d2bd2f1eea4e5bd8a2c40a7e0d99dd04cf057faf864}
\pessHexLine{3215ed7305bbe7cf629a6618331fb028b091a2dbdc00a1b096026fd7907668bb82a2c18f03aa62045a33e48f812480c5277bdbcb3d27814c78ae17789d8c1770307fdc26ef2e34483a81b0e83532e395e37565c91cc63c1c83511061ec16fd27cae2b1b885e29b6010063ca86fc315064828634b9dd59d71b39257da82e3073148cce203a13311ca52991ffb78772b4ec613b8fbed9b554c2e65926946655341}
\pessHexLine{830091226b1b980e4f03fd12305aba76c1f44309a00976d40a5173e48d0e3376d0b70a3cd94b0ce593b0b04bb20c8c87e943a31e84c6487c18503d4cbeb180be9046afa529d9d26968400de61dcaa7ba3a44b6ac28510d183c4807a402f3068ccefbb275c86dcd046c005f86850b22771b60de4c10dc0d6c8ebb66a77afbd4660c72db26289a79724db29d094c784b32f2625805932c56c50ad08c29046bef8c}
\pessHexLine{af6dbc0900c68bee01a6c602d5577ded1a7ee66006a9ac191c874bd73163ec1208c129019b15b19a8025911774c1695361f44b04ae5143eae2919e669fef5b1d2a426dd2848704671c86f069b8acd2a58b85dbe92c2f34944b502a3235acea1aaa1613afd57b66196296d87caea37deb41efdf482b3d779002bc1453cef26e66659e83a82df38ebae1f0b98209781847079ba51b45518fec84dccc17bbf0a731}
\pessHexLine{b431e656ba00690b9d71d499094aa064e00158316617018f66cabe0462cd5819014aed4051e2d83922bb69f5486e32787f597805310f67a68197434b358e57bf7c2b705b407296977b61ee41cb5b9759e70ee0356cae8fd02b500e9e932e7ffbc322dd1fa8998489778e095f60f06d1743e2b15835703340a66132fd6054a80eb84777c5a86a5d808bc07eacf463fb58cf7d7e3b7bf89a966573a46e592f22e6}
\pessHexLine{01898bc26dc8480f824903ceb4be38912995cc6c0ab209771b040c4a6c0c83c41ae733fded5f51b2c0fa644e513b5a219d99059cb7dfa362405c632ab8dc3a4c56276364fe039e3482527b5a9976a6bbbf2eeaaea3610637b8ad0cf18643360006b508d0c5e2600141e2e02f99ac12fea509dec1e589890d600e290dc902cff4f7b1b59d3b7a4c541798f406c656993854e9e27e8690911b1b435107868e91ce}
\pessHexLine{727342042659e1cd7c0dfb35762971d3ddde25aca16083cf60f800ab5813782e3df4c02d2906cc304ac05666b067fa6e6e8f8124bbcea33b17fa39017d4ec2b185b98a60c6ba12a8599438170cf828dc1be4b5f26fcaa632e414e635405005de8211c37133d660049aff98f270265a7783aa05737241ae315b8070a5a36fc6e61b0dc900ba64eac39a0237c34020cd50538a95a62c23bfe1bddbb9cef68c9815}
\pessHexLine{2ce70163cf5475d077a3e18e41f06a60c0a16ce08ac02a919c2031c293f928a01d8ac51dfca86c3e77b7de00d82ae892a0bf4cf4907959048043400663f02494b1bac8306be03d09a991460796b600b205c0636e81b1db28fbddbd5f15fbde5a40f8eecc4b34ac6ac09430dd275e794b8c8c48e09472d898f3413bfc7f91cce62e20a8069e10f8f34caf2bafb751bf00b556cc689d78862479b66d017c80d565}
\pessHexLine{cb4094a0e692952280f668cf8642570db0bb39defc1c51bfa1bac173c8c71edc83d3ccf42f6035067a0f14a9dc2a3733ef8d64e2737c8ed2ae002055db1874d541ea5223b5f6614a97870cd20f37292bb7f93bf308799e39e01f3c6c8032d60e001b8aa3858155e77664c3afbcd6688108a7f4b92f3e80c8d101d1e50c7928cc62e9c24073a4701dbe427217191a6aac0ee0209864200a6ecd09ac89a893bef3}
\pessHexLine{e6e6dd96e040c5e9b0594042386fb8395c2b37c9330098928ede23f008045f556d9230325a564d20558f388a4df5c8213de8fc9e77fad6f9877f80b5b83d88cb802445c07fc71cc3cc3201ea986139236f477213b033f8044ad3ad679addc0d0d96658b94f076e6e4f1cc2d06fab18ca72a8d9f10d0b9496ede390dc538b313a8660813225c02a5e065746836800a73a873986f2026401f533a76f03c44c589a}
\pessHexLine{d6cbd5a3383133a417925132aeb27447e6a555d00160d7a061b0b1508c20e1b1b4000f667266dec8f19a0919adb457cfcc3ad0eb967f9b2f16a0795b1834938d6ade2aed428025884c079cbca9504c05194d01ecab01d44133243d08c4c534ab7ad422b95718d3fa72d016ed64ae9d007f02202e81336c0f0001bd25a91cdde850530e8416b20b06d299a50ea391b05806f0cebfc2906eeed256d291c678f5ce}
\pessHexLine{1d4367222fcfaba269213c236f13bd0bcd3055392a8cac0ec9240a4825c021b871ba7640430de26ff6c3f424306bb7c1166eeb613634600b1629314547e0fd13603e8875029b0d120e3d246610a15500ee69f685a3f9b86895e1665b97392c8ca98610dbc22cd11d20a75509575c9c657d3c9e4919300f283a865755ab4c4f0984c770c37284dd4e1c0ff3c27cbc0571dbad3267d0317c3113d26865326c4c62}
\pessHexLine{fe788812a089e2b50bc3a4cc367440744308c8a890c684b1d07df52aa3f966b78a90008767ae79c6f42acfb48e4ccf057b335c3f113ca8047c0229af3c01ce10a921be9f8964bd51f96abde73f6fbeb62da308530c896000671d52afaa21a2332aa6622cf0bfa64915e0f27a06b996a5cac6ccba4e4a4ed6916c271307f2b7c7cc1aa8eb9adc5b6572bced5666606226e556aa412a40ea994d826583e13355f4}
\pessHexLine{43893c6e945506a4663b94669518abbe76389f1aafb3ecd52be53d47de1ce3997525b63189c992f1bf606d85a545150b8431dfa2143037e09b5ac345474d81b2d78f653fbe5e01b262fe99569a5595c1f8541392fc47f4d2ace53d0fe62da78b2f705fce79e58972330f8be2d58bc4caf65b1c9efb191d44ac2bd6bb613623087030cc35ee73e8d6c051b8567d1cea49826858a164512c2edbc4d53678a8057e}
\pessHexLine{a0d452428524f8261cb3e7167904f42c8cff690db3d303ab3580227656a6b03c5f56e0cb431e1043a5ba7a34c059df0cf7e1d1fc3fb6c292ac4f86b5adf13f10052612ac4d6601e42fa1ce0c0d07828f2c0b6402fd1333c133fe00c84c8816d24b07f4eca7b6d7ccacc2b29975561416b3322a3119232c9dc252c29d72ef4088948472c171430bfe1db80b284dc6eb5df9fea0b6270a9841611a0c6685f77c62}
\pessHexLine{00f3865b24f9051d2dcc34d4992698113f701c9a2ec1b4ceea7c521f0bf8b9684c4386bfddc8277c3f703d541b0c9b2948b41386c71e56cad41920c78363404213988937823b7b1e2adbc02242bd89170de8d9a1fff3f17ef7e65e4d325ba0065799785346cbdcf31a4c8149d4044b3f160c07cc4c9750bd60fd27c1b4cbd6c30814995f7758dfbc4ff7a5dddeee2527c93ea4e65283fe1b9651c83c020cbc8b}
\pessHexLine{0d461399fec5dbaa14013e903c942f412f6504830bc074e595c7787008d3e1ac68a1587f907b3b2d31f985e5b50938b2c48a758024ac6e4dad2432aa5563be69cfadd0af303c5ecbfcb1ed6c8576fe1fd4508038876c33cbf718d82e489f8605e3a548a65901d9f589179c1a6ff8b00e314f555e36657fbd6fe302c70dd70adb5d7938e687441b92b7b9782b069397c18e3cd04902ede095192a4c656eb4a283}
\pessHexLine{643ee1d719d90fe9b7ed1a763a04d799ec576956e395996911e99221e69259627944aa817f19d0c1d30c0fbcd98b015c60ceba571ad487c7dbe56c1f7533764c25978674fe60f4d9013bc18246e9241c316024e02d501dcf95e0031caf53c24f4956fd4e2004af33b443b420bd83b2c12dc290b70a3bdb99c444d0390f975eb97bdb38878ae5040a161c93ca4a4795411d478e3aaf1ad7cd635e2de55644bd84}
\pessHexLine{b1683a803b92fd97a42c13be678894849a36df99740d684ff05e8ae18d7ac7820643bd29e35f26fadb2ea8c4c08d70a784ebcc3bc44c7b2c7c0a67c8922d9af4a432fe95d708781934002633cb0c2f6a26ad5e3490038b900b3322775a7626d760dee9e801a040411223eb589f05fed9b7c612234c470ddc6578cbda6a9673bc7034fb615a19709ae763004a92678d0550ce395e7d077f8de0fc8c25a75c87c2}
\pessHexLine{22cb4e625c4a724fc244772cabdaf1ee39031f3080db6f0eb325559f0d4bd60956732762456f3e47d86d461f66c5f4a82cb9ac84669549386630375378d50b087c32b43c32846fded57fce67dbd5d76d66424b97281b3c3f4f2ca1e7ba67567d084984dd06c885dc64f68f3561e574de8cc31495fc0a4339a2d15a3469756812d2617a85cefa55150ed12c1407eaa47931db75f8acde7c823c05356cdf58c7eb}
\pessHexLine{402f18d4c7b6b87b5cee7a7d702de699503e6ba599bf4887ce8bf14179af22f858312c61069a1820b99a47db1e6ec2f3ee08c081b87838fb87514caa955b81a1cd0680c2c518b9bf5f86cd03d8fe667991465b6eef427d61fa0233ca406d5871d49b0b06f0f0cdd1e4570266235b9d0c29a860fe5325586b5585ec19a6efe045f1d98a6112b0b73ca18271b3bc77215870e9d211ac81f470ccf2cd489d9d148c}
\pessHexLine{d444c98e46153e0646240a3f140dd211260f70b142b161e120d5d2b3dc73e415e5ea754a2f1cd17ca812b0bdc56178fdb4769e662969590d3d78002d16a34a43869be19a0ac485e9bb53ab437a623871563f75d9d7170d68b8f7bf9cef9489138d35262a2f6e030c0ed1088a158c99da1a5491c938981eb9ca0411924c1fcc54b7b56052f5cb16ec20657bb49e39891d7301f0e05e28c33a59c9407380593b94}
\pessHexLine{a7709fa7455d0c306165c64638705ea3eedda9978de6804cb3e893f70059092bd17566a6c704e05985263b4d3d7a5ef1538ab7c335859a190fc12a61171de8da8b8633ec047d6a9f670fcb2d15efc3c56c18571e5c62ba144c1a6bc1b5c27a243e0f396f8c60581d7c546145245e12c33a8257bad65e34a49b7687c6b3b295a9b0791ea09be1821cec18e4c3384587a4590c3b6ae632022ceee019563203a380}
\pessHexLine{0dcc92055f4183e445c339105eddd159438f988aca7055958465c60fdb32e0246c0bf3f0333b6f2f2c045b4b321076567987bf7697e9f63005074308ca302c8965e98ce6c1b1732919f69b62cabc9804776958e2deb3bc8081f1c99890d61ca325e365227233637ce22018802dcbddfc0fb09facf5d82b83e598a232a35fa614c7c736efa2b174060d365930274b4d82db9b4ef244eb52d5d9d94c014264badc}
\pessHexLine{4033ab9a559939f4983eb2369ee3355ed30619d6440c4d9bce9ac9325416b05160e4fde29e8f9a5530e8aae0e9b3b5c9b0fe18ac7bf484fc0aac2857d64e7658929622af0fe4c0581aa6e0639922d3e2e5a3184eaeb6926d45c9e85603169f18472d40f9b5612e319373969e794b82861bb2cca5d2b9695260b778ab93952a2eefff4016bbcbacabd17205f05044a844afa50900f5cc280a58a56a3d164589ce}
\pessHexLine{c2738e7703a3af094328c25c3e840303de34ad746416200141cf056cb436d63f332cc46b2df04f34cc10d7337359475b595b921162d29a7e852c8c98c9c48b32150808109025398db2244d3004ac152682636138787f932db3cf5590630996051ac682de53a7e22f6d276b2bb84102969282f52e5acbd9a5d6e9ca589e93219426489b44c1480c63f2c04289450c68438c537755464e08781fc655c1c2762ee8}
\pessHexLine{2a1be347987957f2ae70e1d917338700eef4e258e60006c1321d5565ea0193afeafd802648a15985220a9eef395e48ea8109f8590e16f40d520fc897182d075f6bb502280e2c39513017fed86dc949a3e079f676b1738e00c4be6515988a5f707f9449db79bf31c35a6339806098395728dee18041363c12c0e23559ae1bc38136321c0c483fb3fa732b8112cf9cb069b8775c2d435598c59cf70b6c928a5996}
\pessHexLine{08bf78598797f6ed75c3380431859577592d23267ae602d137cc6fc608cc502dcbffb0889e6522088d060c9bb3209c0cfe30ae87ebc6710815ba2d1a8cc8f2585c15ee1f37d801404b983f0b12e245cf85e7e620f5c03289014aca81d0c3c5b763a93a278d63278ab475d01f205a7cb8634eedc60bedde447c768e9010de9d037288ac21e7bb6279f0646381f5ec2074e50c415b0c82089d28655dcdea9bef7e}
\pessHexLine{de89b54f8eb7de59ea126f64c5960e985202fe33828c250cc8938e61757821ab139733e941d72af210e9e2eeff32dbca719bac6590141374c6501428101058754e7b560f704ceee5654c9669a0035339659846186f8e0a16c55fdcfb135fff38dfda1cd40e4a10309bf03fdab0ba0c0f348b4da5728e59240d504a810330476be1bd3b586ed02529423f6ba68e8ce2e6cb760900de1e8f9299220be65d45e657}
\pessHexLine{b2800704acb0455ee70c0b56587f8fd5820d5c36cb6848db49ccba9cd6fdfbdbf430f8c56f069ebe75bdb1b08e02b35859c77c86bc6c9cf03f005040af0d700cc83e649ea248a6f9ceacf59735e602c82a5ddcfb5e290d96c5c832018ec33b3816a91fae47585edbc93ed76641adea105bcc3364c7b04b653a83bc40bf9cb9aefb21ca3aed6477ae2c61c6bce910378272c9a267842241c35e66f41d58d18417}
\pessHexLine{033d18792c30d7a167ad331c8b8cfed281fc7bba7ddcaa60c7f3595300525959a9b0ce9ae5eeabf24c3c276a0e22351a47504bd613e62cf09a11c05307ca0b137b5f71a743bf003708a46c25c006775ae19badd69a75e78087b0de9e3059c5ac1cab1a2407048d419157ae6a384febfedbf675f965657f86da7a1b4e9b41ef9951099e2605c8616416295806cb3374985cdd030f605b0386422b09e580e38884}
\pessHexLine{94dd2b7151f7bf7eddba12ea78afb40b093c9e182605b4dca48325022a62721530929a58208857eddaaa687cd58050dc9db06a5ac744867bf16d3de50803ef25be4cf3a658743c207741000bb0662e0c01d5dcb3f4b2831c2a1380d92cac93ce2afb0b3ade5577205b835745c3937f8664c0d075462f3b5695a91e962f3ad856a748601b9640eac812064cf66acf11a39d8e9fa4ecdfb6b31ca36b26030c40df}
\pessHexLine{5db0a440671a6edef402fe525283882aa558c3b1713fb45b914ae461b28203d4d95cd0ff21ec60ec129c27b39db1ec028c0b209783d569dc1d65fa79485ca67b319979e954d5960759c5b15a48b1d774cec3d8f9fd6e114096d603f504a490dab1d87c9525b28c071c0d98b1e601ad2a96791f804d98ccda032364d382ebc587eb8631b2356a3d332432bf054349b300e7f143a03406633c1473b83ecf6d2e46}
\pessHexLine{2bf3d85ad15189cc82d9578de4db59facc8bcc9b51d4a1f6a9e90a78cbbbe80a587861594bba63c5a25dd50be61489bcea942b80234122039b405cd455a338b659de5403f0806f49ac3b02f75600c54563ed15783e40523a04d6821d2a5ea516212b9011d6c5e0d9dd255af9f7fbd972fb1a8c68866963487c036b3a09a04dd8bb020bc59240491a266a6f069ed7831f456952e265636e631793f4e55d1ff0a4}
\pessHexLine{c42863ee4695c4733ca6942da6f2622e7e28e0a595d57605836e6bf2051c4df11a28cfbd78f495ae18c2d14510b0bf3914c7c210201f5012c6b02a2692060a64794e8031e680ebac31911516292ac80ccba9c1aa5e318cfdcb6a9a65023c6b5374585d9f58b285196860bac06441e3314096900b9a15a878491ce20046133da091c813fdd1eac8f59bfd98737873c94ddc6c2d6fee328bae6c99858143a47234}
\pessHexLine{6d99012fb3d04328e830140f49ccdcdaa2f5bea6f36fbebbcb6db7f02c63f5e81f72041b6fde5bc98a5080ea2672fb3d3a80562670ee2c585a13b1b0ef95db7bc1bb2ef4cb8671209c36b2829faa43318564004833ac4173ce338dac022df44cac2678d0c90b71a0909d55a3636291a773d1516787f3fe483e129e8858669c2c517a1a48a00480351069593d08a204874c36c8e004ffde282ccc0b9d1a0b071b}
\pessHexLine{ffc2211d98d1284013ad61194560b2ec1d56a70d1dd6a403039cad1cf26708d86f953ad3e987ca1b84e09836db178ee77027dc16074bcdeb28aa33fe5273079cf59761ea2af4a560ac4016649eda037bdace242ec07b26e19dd78de753bbe516e8b62433398c64325bf02a080eac3790566a1e94826703502991402cbd66a644de57030301b1665acde6e2b950869171dcb4fdeceecc98690293ca56c314fd58}
\pessHexLine{a4e001244d65f65078d8da0b77640d93d783678ac83cefc94420449deca5129cb7c206bc8ff0e89e4753a26a406ac70ba98989b9bd1952cef6caf2c3bcf90bb6e134ebb05946a0b03890bdcc9e1da15689fe4aa94edeac7c85be742f980831730723426598323f17b3ba749a78cf1918a83147b954131dcb87b4f83cdbd687c03d8d0484d51c040d3d93d3336e43485647d1dc06ef706f52a768594b4a26881e}
\pessHexLine{33c159d8bba9fe6c0f5e1bac6004750e0ddc88c9caa01ee801ae04ee95072d86a9213a34c2c3b856563190107f0bd8a57d9e6835d72476b7eb60b25050a6cc92a7c0759245eaa87d60f27db8d4d3b4a7012aa954030fa35ca84c11d5423a1f1dbed7f521b6164eb4cadc448d458fc82f9481046b1f224bc7a6cae4f429755e84954a03e825187191380519f8735af7079beaac8a1be0ab87dbf04c44a70593a7}
\pessHexLine{e283016620445943d16c695812917a70d9805fc91099df9a01acd3ba1d3218ed5138cba01b9061682d60b9b429a421d516881510a395265be3801d5a8172f33631efa33688f3b0eb2ccc253d6f6a386cedad0bf2030056debbca8ea9c19d283476c6f6c04873c9a36100125691a84427b06b96c129f0e4e992ee3f6e6bb364513d4cb484b5ccac3c00d4c5446270832c49ddb5abbc2501a1624622a60333200c}
\pessHexLine{be30fa038866a231f9b1dd3f6cfb12bc174630c3a94630471e6144d650f11061c7b3050bb60ca20ce8018160cd1a164a66be95c878ea7049a77bebcc9229709d9605adc18f14af15e8eea4cadc9d10d01da1b9e6c1a29f0c61872901cb4dbca402f3e52eeafa7d5b2c677db6bdcedc0f252dc3bba38d06e010eb6b794316ecd441d0350f8e2d0bad671a4e105c09f28e45673e80cbbefc435b022c2cd3c67328}
\pessHexLine{a62fd03239d372e60559b0c3c88c84dc2d0207918579529b7250b69e2357262638d5c68c7d53a56c8dc3f7a3dd1cd3250380b36015ac754bdec175c9c81cb72c6003bd4b7461c1f4c4da13199c453055642eccfdd3aee9fc0078828d031f058699c07b5a9dba45d7b0a34d09063c46035a02cec82bbc6044b06d5010a66d82e92fbdc5970c62b565b5998f0e1483d90f3c43025704ea67192103016d4a31c283}
\pessHexLine{8cb930774060393ab8760b97538ceea90011be6828472a4904a87dcb907b2343d25a75e6e84eac9215f5aa1201f74e18dc20444c4ef2f4b9dae861130004af5b9ed505cdedb35d9143172caf0282e4e350988a77bd2d2800332d0b5e85b1c1f0ceba87bfd789c22a58f54c74fb82317cf36156ebd64eb6532ca198195fe699f3adf1a8a882c1c33b78dee463495fa6248b81a72d4956a6a8227104872a534dd4}
\pessHexLine{a9a100022d175b75f64277ccc7c6ea0a704d8e21d74d00e429e84d60f139f8abc2fd36a622d782c95e78d785e95423b8757cc9883e2e5adf1a4a196a73b20a423702fc7195ed58f3a61f63d605180186d3a15e5e850063c324ddd0312b6bae26f8970f657f723c74a9c16794e1643630116967b26c907b26784c05d6d30103c3895846e369c1aa3ed06f2c3118427ec9886e1efbf6e4f42ee0ab24f38bc0a840}
\pessHexLine{4d542c3d77dd4ab2600c3d74aa5280e90b7ac8aa170d0824dc61e815084abc7c28fb93439327c0151c408c4ad50320e706010758d3707ec159c00a654a37154c927b1e0d0e8847a7a053f1656a3594c2dca00d78b9e899624d30ef10e01b143c26cd04cb4c051986b811d8a1c4b2204c96218d336a752fc87973d5488eee95e2ed101510d92c24638604f7638147a4601c0749bf0b2c632315c88eb60d1e09fc}
\pessHexLine{c614a007c84cb94e9b7e00bedcca38cfcd4f667a6c8c6308cc0215c0cfbc4c0062c978169a9743902ff488d9ed59f792e61970a86b79d5080ec2692ccf627300ac23992e40042c94244c6f501a5f98ce17ba52996ac937d021cd5b7d91b177329692ae9b8743bec1eca3431d97c8cc8c2c8ee3a8cada8101c186781581cd3ceb87c5647405bd87330216272a620ef9970de370f78507869295a1804775666c1f}
\pessHexLine{d17f6481faa279a991892a7586ad6390092418930299353cbfcbcde4178e673ff48eb7fe592b1ea80c441b52e340be5779eebc8033e076a11b68b60676ef2c6897994b26268096e25f3a3d1f5259ccb7020183662959a0e10212c09c05bc59ae2af3595a8111d45402500ba3ae9a64ca94e180b50259a57af6eed9c8688edd13cedd3961075d615d3b1b800698060a0cb2feffb59d5b8f5dc77185dffd33f207}
\pessHexLine{d8f7cba31240899238564c09c86b5fad016852a148c779f07fcffa3645f1cc993139b30f0303022c51da75f6eeae5aabbb6aad099e51f916195f4d350729373795e40a0a0f683898766b202fae84548ad2c43ae629ca467f061f7b45b6a7726f47d03d69b92ae33a33d1b3b7aba24a3063e69585e16e8ee791117cee5ab6cbadb73a8ba0ac0af0088557228089a46a2ee8d728e1b52e9211950dd3f4ca76c27f}
\pessHexLine{fab32743da77afaf0e14283c8250f0c6ae0c93c716bfd2b2169b7446849feb19a1e034192aefeed08ee3fc46eba608e2dc18c76380776aa364414d515daffa6803d696e283291c372025b82a28ccb5c451cd73a8624478ce4c9adece6df197ebbfdfafd717fa7643af59c076688fa802207c92e8a86b169fd6894f90e2b46506bdb1958290685f1ba3152c657b7922ec6692fb9b39df5ebaaccc2ce8232634e1}
\pessHexLine{beb92f3c13550d5496956095695a984b9b09a86ba6feaef8a04b4dc04f282f77f3d92981ef5e5faa51afb5b87b584c1523ed43fb050a0fc81b548f5fabd9c95874969b38be0025c2ed9df30e0e223ef7a0dfdab07e79f1fb6f7e14bd99c7a9fe8b7fbe9bafd7ff0a847cfbeaeee70bb97a8a37ea0a3134f4a9944b5731c284a23c11fdb1a6845fb452bd5fb5e6bc2c7df00c8d7acea56e88e43042787bf7cbe5}
\pessHexLine{dc08f2d406314b72c5ee9c050874d89e538c7b04760191f680bd458b4203a6fabd3b674362ec5f259a179fa48b2e98a9707c3d4430a337236370b7027a80230a7fd034859279319c83e1b76295e66c33de452d5f67bf4e60f7653bf0c33ea41717be4edd6f21018b1f26ea4dc87ee320adc5a5359bb593e6d656c26d3590f5b453be4e4c0fb3c86c8809aa0623f99acceca94cc40f39ab12aeca875770e57c5c}
\pessHexLine{3572e31b8cd98f38abb5de99e56e8cebd5fd2ceb0bca250e55cea13217d1135686d93b6ffa8f386e2a2264d16c4c19104a1828d36b09e2aade6e59e057d3c3f4fbcd34aa12d59a052127e557510d8be02e5dd3e0cd5af0313768beb86044df68e88e9ebb8d1b22f9d5e6fc0f7bffb22e5d569ced4678d17aed7ab4c63de269a0bac43d1a5fa888012911c7dea60a34b3e0429b0d63387fcbabf9feee2f6fdedd}
\pessHexLine{4b44d6187a51e9a0afce32d868e61043ad18218fa2580372234c9b1ccd7166281f5a9cc2b348c2b8e5ed3c5cc20224937695a6f7b045ce94fd47353470a92ee9b90593efeaf3e07685148d385b546a70893166734330f7a59d700bd79a4c2609409aa5af9369e3451f94948802eb60eaa4aec66169d39a8dd89c293fa33a156e0de4ba5cc4c2406e4f879beb882a50db9786e30f1603a334659e94193150d9ea}
\pessHexLine{6d6ff193ada58c82405e75de1ccf550a0c3eb4ca5456b60ca4d2e01b398ee26ec461a319572f456f2229e114e655852396cd5ad1adcf9bbfd38bab1dd595f88e7e327d8f650cd2ee232bdb0ef02eb22b8bfb93dd36f6984a3d4df837b5e6424756699e2a13fff2c797bfc9a67df77a5c394589b22e9f02671ba2cccc5f04341b73f3b6e0f2e32399cf45c5ba9b308cf09d3e9752719e8db3b4d311bdbd9b7f5a}
\pessHexLine{0f0414a2968f17bea8565003e3bf81870904ba0b6b02282dbe39c23b2227ab46a1f1862060551eea9f6f0c7b4234d7921c4da0de799b8aebfa5208898bea1ba1b916c41f8fbef420d8211a2784b1f27434ef8b46f5ad64d052bc319c8779e7b8ea12c655deed1fa41be688c9a836ae38057199f2c97ab0bea2de1c82f8b3a8ba3aa17465e511ce06f44fededc599b31e110736c52c60866b04457b9ccd8b4d2a}
\pessHexLine{8c606a05806bb9d4357ca80d0b39474b8f60fb17ee44be18c5af2fe74240a26ff1e6a12dad047b5804774fc364de8541c48dec3bc6ce5339480441e835e8bb293b69819d44399f8279643c151fcd892747124e753934c7a7a032e0fcaa3c1d8dde8ab1828a4ea4016d2846f4708241d7f6b6781e2e192dc8c18c979dcc4bacb51503136ea666d582e56d1f16cf3fe4eef4495541ca212e2fa8e18a18c66df1bc}
\pessHexLine{7cb73e150791432e9238166ba31f733d5ecf51696a9c11aa424ecebf19278ea4e8b4f5a698bcd18ed787bc3114dc50afd2cda856c1046462f575bcc33a3da3b2d3d0e00e41b9cfab8e091be62adadb52e6c2cf8ed5058c6ccea7037a08437b383c015769fa3ad3b5e5b213c0d3fa895e7bac8a3400986746f2cf14612fe663fc3e66f54a4de74379a0adf948914064242118e6f5b22af7043e566876b50aa0d2}
\pessHexLine{caad77594d103e5bf48a06d48d0b72b04224e6ff23b8c794e7dc74223255eb2c20ca25c83384e3677288ce25fa8a337d92a328997761ec949594bac1564a5f737c85301ff9b263ec6467316e29e778e526d1862c4653db70ca41c93a80b3691637ea213a3890a4f8e033337d9a67a33a946dae6580b480b5a5226df57de3f361624d4adb4a3e463b2f196b443dbad2142e0f215651d9e205707b1394dba70bec}
\pessHexLine{6f9fed61c2cc5eb92f0ab27b8bb972b7ad56eaab431c3e988c7c53a295a5a24ec7b498c70b912ea3a3b5e36c48fffae6eef5c36822faf33b2d71d3c405534f4c052624d599048a08f2a5c58e04cbd5328d1f0d2324648be63a5ddb3e4a117d2af54b8fa775a36afda4498762d4e2c65d56897c2886d1c5bc36623f6e200fea71849d4aa675a7616f0de43805fb949ea60d083c546d678f36ba52f41a879b44e8}
\pessHexLine{c8357ba500818db093c7106e47ac48fa5e1bd3bd506e8ee60ad79be253b133323886f3719adac595e552f09e2875f6c1a10fe2402a20e2d2dba63052f238a0cc9bc37924f92c987252adcd473769396cd197135cc4c30d7303339934d79eab4eeb97eac6b4f9ee01e9bcb321fd718df76fdf72407a18175d30b195f41f0f6b35ad54e59a5d22929f3eba0efef0de398b58b7d68f769acbda7595be40c7d0fce7}
\pessHexLine{6532be18cf2fc718f2c36332210b51e52c82b551cf9fa987c262e5167c89785065b7c16d461b5ef525a1c4324b451572f9156f0feafe3a42ce2b2dee924df6e2c50d351157d0fb053e3a9152d1411c0fad88629b4104961350f295a93edc1ecfc30c446ba2ca675d6539e543bb630dd9900ac4835c424ab53a9bb4bdaa702d3e498eaefca01430a350dced31dd036df67099cdde9015d15819cc272daef04229}
\pessHexLine{a2003d061f6d77415fcb32a62952d484f9575a36d5d33bffe5cfaf2e0ec497dfc2165c0b45d10e7d9d66f2eae2e8268f487f67d61bd9260942164793c2d0371433549c5915e3f46abeaf54ffa9957973ee9418470c1c8d55c78fdd2adb45f9a6acc1044b53821a8ea345ba2992e811536ea97e41d4e1ef85f3c30fff76c5c3b45b45fc42a479dc237262d7eeaa06823fc2ccddf4a32b94e30f068c5aec669bd8}
\pessHexLine{920925a9769d5b2947148f78de2bc1352d802e443d4b290cee0a44237ba1fd6be9beee7892e2aacd69bda56f8f2d557bc361a69d8de5fe7ec69cd90052e7b44394c2b636abe92a8f256eedf52cf69e397332a19ac6c9262c10434f2e20c3381bc515afc8036942a658b6c752bb739c9ea21884df87c939d3e4dc4f33dc8dd4b950a0b63c073f56f1eed361bc19edd53757136e8d89cea3fd2db7e5c10c71090d}
\pessHexLine{1f626b22342ea7d0e90a333ed17464a6adaa4f62680b1fc87236963ffc65bdddaf2e4c419d53c658392f9cdcf0e4995cf8b695550bb79f429a3dfafea153d62971e03d24aad1820da1f4717320dcfacecbafd4386757ad53ea526e6dc8d36aa30a5818063f551acd08988a18253347fbfaaa0cfe06e635c363be9a4f0ce83a8ed297712dd0cf2a828c922e0dae22a416259e91b55018355bd6f16244a7bc58b4}
\pessHexLine{4a00f799e235fe7c1cd7182620fe823b186a1d636e83d95a2f3b33060e7ad1323578646bd10a0aafe5a83f8802a820e4767addbe7cdfdfe17d7a6fdd6a29624b56a3c080e866980e63282539bd86d917ce9280ab85fd794e1feca4d3144969216663cec6f2e3eb71656623766d1486536da3dd18b38fe27cc036076bf4265c22525c8f99c435a7e0a737c66fed6b1445dae9d4f65fb443ffd4ee3ebd13b10186}
\pessHexLine{2403ae1b8c30e1288165c12151821bf49a4aae187d16e56192ab562b73eb22bc6d9f3baff818c9cb77ed4f174b2577848444f8adc7eea626e8b4209a12e9c21f567be5e85f14e626c955e115bd9576b47a088d3f279443cf5668607c68d8f8668cf77f7eff8ab6fc8fb77a1f078c8f182fa44a9d49cd713a2c303c8e03da71e496a454a4bfa1d7127d8ee2fefa82c559413acec2b4f629abf5eb86f8f69e28a4}
\pessHexLine{2a928ab2134e72a8990e87197c17a2995e00b369738d585baba233d8ed64a10955356d8881ebaf4f5f35b60f6704dfbfffe5a7f9e67f2e2cd56127792d088b2fd6ef29aeb7cb44e5afb5310484b5e0199857faee75bbbd4aa45bb1267df06721bf2fc6f871ece562015a1187c131f7b67a6a8f2e8977cdc9c0e140d8cc86edb3a9290ad08bc51be5ca0cae1fb631e2f635a33bee7aee2f3e534333e2380a02fd}
\pessHexLine{571a3856110db4056e381beb92d95d6bc1aa689020f92da21196f72b7fd5fdf1c1f1fc0aa384aa249619a5e5828eda9386221429443a4fbc6c410c8d5982ff62d5cca2d739688dc2aacff8af1ae0bd5797aa3bb8c330530c9e4623bd18d1a0d8aa323dd69f236b3f272f5e5f15e2f22a8231ea3d3babefdfbe7a648f9034c4f9e8850a5d78720ac82a8f5015fdf2b8d6978c55bbcf5a96366455a31d9559f4e7}
\pessHexLine{b6608d90e1d77f7b1748dce7a5ef252881be2d92f7fa6462289471d1b85c8432f57f51e7cfa31cd299b40c89666a679bf8d46dfb9fdffef0e281e3ae5975553b19c14a873f5836690ec4c4459893d22c96a7dd95804f0a963a6eeeb19a62d0bf213275e2d98fc0986cc5e89db7d1880f6561a9dec654f9812f3941db2a9443b7c010be1c83936c7da1635eb957bd31fb8c287edfdefdb4fedcee696a696162db}
\pessHexLine{8da73da3420697bb9882d6e8c4f59e9b4df4e694e25537118acfab6da4c8c0c62199738f47b8fb8f4b58f7e2d42e084aea8b77466d9de70e5945047bca2620234c639230bede160da01cde2b5ff91d0f3bddc94df8c9480e51ce6f85e7de5ce46b95118c3c16d2e1c2b7e1e8588838052920b38c12631e1efdbd51b243facf998c1dcad4aacd4fa666c4726dcd2c20d9841ea3713466f939d3b062c04c214ee1}
\pessHexLine{5751e5d8b42819a912f29df4024da74a372a03a2cf7ff24709e8ab9902ef79d129c6dceaa1ce8ee821f6136bf51ab438c5e68508300d138ad42e1a5ddb7804fd032499ccf3e3f8eef5fdf5a047e909ae56e4d0a36aa40bc7fd3e837b4291c7354914218c7efa34144ab489e343ac6e5b7a72afd3c308fece1b49ae63dc998418a2e16aada4191c9d0e0d5353ed135c9619471657a72919f954150553ac4dd6f6}
\pessHexLine{f3f15c05e26a13d5a23263a55110d0dd56cf40a8758bf4edec900c553c8c20549573d1d496e92ac74dae9d0fe4913bfe7158ac8fcac1df9ea8c9a33796379f6168bf96a325acc55ccb684ec07f79a598aaf87007b1cf8fe5ea65e07f6c10fdf37618faf150991678ae38102ffdea51a217464092d36895261f1c9d68333007e84eacd3872f018d3f61246568b48ab5528d3b7c4a377e5f05450e941c99490a28}
\pessHexLine{1316174acc59654e5f4a48b53e238687aa9d3e19aa8418b933531cd78a944fbd03957c8c0ce8bb0b9d93bd50f03d67ac3bd684c4aaf695dfeb190fff00cd2e0cce2c6283da0453b5a033cb82016cd2638b9eacc5e89978162f16de1d0219b597866e6b641ad5b5673ff9d799a3ebe18951958fcd5e7d2a038894842d3826bee77d101369d338a60c2722b57aac508ec8bfa82853f7da184fbeb3bc88e3f10421}
\pessHexLine{98c79541adb8fa0ac7b743216e0ed5b1c81db93e109960568cb494c055625545c553a6d1f27d32ccba88e3df5743cce3fa85282b698f25dfcddcc2f54a3ea96239a17862501931a5b7cee99682324c803226a732a2ff29f86765ce5f03b94e95687618b4634d30c6a2e72cdcd905ce17e6d2c22f6b60153699aad9823d5a3703ab351b05e5fd8995f11f6f90f2bd9e8b8b00492104fdd62a0ca122bea7d9c373}
\pessHexLine{1bcb64845e8ab62e92d6c76d9bdd5c709b8dac5718ab3f3f8c034c5c45b143eb62768cf1ab388e40c7bd3872d05a458a30d09c54f6c24d7326bcdeb4607a3b9c6d94cf4a3811c54369df6cbcf66a204190966b517dd0528d80c9b011f0ea1c01152bdcedb61607fc3e8f9de8859a27dec4a79bbe8bb1a262f0565659e7daca0f6d0148f8562945575dbcd22794dc906b0dd5726c99070aa75a2f2ee433413c68}
\pessHexLine{e78e6e16b16b9f1a66c861514aa71ed0f7d26e604aa64427364ce91215512a1f69d0f3a440aa736762b80f6bfcd6bb46d1a2378e22d3705e70db582897206dc27b43102736a15de5ed15421c993aaedab6e728a72378d0bea8a2ad92e8517da08846cec36880d3e35354314fd8059b3815d8f642815a088239d8d8087695753e90eb12de56dc4a89062db1c38b12b4d20d47872537baeabbcab8f688b5348881}
\pessHexLine{6d42615a91acef4ee4ef1fdaddabeba449e31bd3882b1a6fe26e85f9b69ac4ce5c15860962a0c8edaf25b47334eb25daeab3175b6cd97fbed9e4c77777af5efce39b37af7eeb73796011c661415a40233c316a8e4adaf09daab5ba1501eeeda810d9a6076a1b8fcdf088704d28c7ebfae2e33f69993e764558aa60815d19e154aeb563461f2b1851c08d7720aa7633a2551122c20dc91e9611b619cefdd7979f}
\pessHexLine{7eb41afdf5c239560fd47f420b5d345e897f0853c771d851b585c3af71faa5684a0e8e8c511df722e778dacf2ff8ee1c0ffcf6eef5f717f739aa6b4e3f24d0abdbadefceb7d544e3db5aa22b4ce3589a46848f392ae4f801d503c705a860cde707932f9ef72b42b9af269ecb9e59fbbb32b322bad2eae84a2c29e8318a29575521664db77ead905b56324432ce22a52c86d94e3cfbc5373fffbc2efa2b2ac4c0}
\pessHexLine{6a6f7761d2a40d5e72c0dd199b818efd46b751b1884371595cf5556d55fdde2b97bc45acce84f07dbbbb10fe51ae750289de0cee3419be305ef8b356d841f30c1cad545b9d1c6a68a9efb0b911561a5afaab7b7a000fce15d084ee2d4ee4d556451971a38cada718fd787d8ea27c2644da8d2f998aabb28398c04c610c3f9efcfa0f37d5471412bbea5e46fbb1a011de59daaaedb8322b8f8c99f0b9d08b4eb9}
\pessHexLine{c6ed5d32437cd1d10f1d5d2a5f50123b9e2f5ef2711affb1612fc4d8b7b13c21215e3bc4c272a845a868a9ba579519f1b1caf933103e8ede4a08da11b933c0fea4c77f7bf7d735ef4b01044707e644a00b3ce39d4069a5b9d7299403f7f52158deb818c30b6cc762338da4bbd8984a7fe6733f4e055d1c395e0ce2e190911c57fc58656517048d015a5c334fa51d41f0b0261d096633e7912dddfa7bceeee2e7}
\pessHexLine{ef563e17ca614af7483c0507e169ba8f1bd94cfde2a0f7c26d8fb89b50bbd87a10681cda86c9b31d0b92d256ec5a9fccf5fddc788ef9a417f7465fb09d0bbb32b8bc7b657c7a060c878a10592d42e3b1afd0b659dc86092fd10baf0a4007664659f45c08f7a4f403147532f73f331dff64bd109596f0419ee87497145118d4bb1a5875e2a815a2aa5f1740ad5ffe2a427f77f3fd3adcf92ecf7d07377bd92a25}
\pessHexLine{77410b4ce4314c37c5e8e33bc1f48aa103e3b81ddaa83fa98ce4372ac4a07433ff41cffddbeffef6bbff03504b0304140000000800000021004dbf75b0c4730000a47101002200000046494e4954455f434f4c4c4953494f4e5f564552494649434154494f4e2e6a736f6eacbd6b7324c79525f87d7f45993eed9af514fdfd98fd542c929256ac66a940b5da667b8ce6cfaa140124944888ac993f3fe7442690}
\pessHexLine{cfc88c0420755312d2236e84c77d9ce37eeff5fffd7fbd79f387655a7c6ecb3ffcf7377f78779baebfdecfeedffe30bb9d2ddbbbdcae67e9f6fdfcfa7a763f9bdf7e5cb43a2b69d9fef06fbceebaa55b5ef523fef3cdfffdafb6e09837e6adb66fc5bfbd498b1b67fe5bbabbbb6effada6c56fb35b65de3afe52e63737b3e59b965d493d7b15450bb9daaea2f656a91a6a10a6dbd085caa9977f7bf3a941d47d}
\pessHexLine{fb7f56626fd2f2cbf52c53b27549081bac6d49fa26b288b8caeb568290a94983bf24e97c5c3fefbca4eb5f6ee6f5e1baddff82a7b89b5db7fa4b5fcc6f7eb99f3f2c4ac33dfdb1a15f5af9b555fc6a951e7e4fbfcf70517aa8b3e53dfefcffe36ff8ebc7efafae46a6ee6dfbe703eef8db7c517ff957ba7e68b8e86e31bf6bbf2fffe77fdd9ebab03c2c7fc9f387db7abfb9e4dfdebcbf4ef7f7f816d76fcb97}
\pessHexLine{f9acb47f7bf3d787f9f2ed3d079eb9e17d49b7bf2cdafdc3f5f235ef88e77ca5dbe1fa767b304d2fba659d7d9e2d7f993f2cef5eed296b2bf3da7e59a4db5f5fe98e3769f16b5bfcd2fef94af75bb4547ff9adcd3e7f79ad77be81193ec009fc7297668b57bae7b2dd2f618c8b452baff598775fbe0e57fec2197da57b7e86dbfb053f2cd212fff3b56cb1d087fef2ebacfcfaaa37bcfb0277f95a779cdf2e17}
\pessHexLine{f3ebd7f541bfcdeaf2cb6bddac5fa7cfafec225b5a942faf7bcff96dfb888b7fb97f28a5dddfbf9a8ddf3568667de5dbdecfafffd55ef99ef3059c3000c66b1b3b5cd12f6bc774d36e97aff7b95ef7fb5fcfe777af1b81863ba6ebeb5753fae5c31d11caafaf16c71b40417bdd977ebce9f50c18f2d55cdcfabffd02dc71379fbd9a126d81befbd4a763beeb21d05cff3200ab031c345d41b66fb3fb00cfbecb}
\pessHexLine{b2dddd3feb36658e6980fde3dbbd26b2dbbaedfe1bbed25d9ffdc6778f74e9555f7873d7577cdfad9b3efb75315b33048dcdadf2ab19e8e69e030c1bfcf205b7fe03e8d9ff1c781bf0f56dbb06fbb9bb4e5f37c4edc779aaadbe514239f106c0fe3aad61de1b9243b2be3790f50f04ad376b4ef8ffbe319144f60ee3f2757b531feeae87277cb3fcd2e68844f7ff75fb9741d89b95b037777844c800435e8979}
\pessHexLine{bce171716b316fffeb7675f9ecf6f39be3ecfcdd62b6fc72d396b372c9d8bf13809dbfe0fd6c511e66cbab74031abf983c7eb8fbfd84e1f3d6fbaccc10b6278d5eebc3bbe5b2dddc2d2fb8e27d5b2c677dd6ea25d7ac80effd4597dc5ff254dfd32fa4e57c71c1353f00ec5e30fc2fa016170cff71e5eb2fb90220e482e11f068e7bc1051f49652e19ffe82a2ebba6cf7ebfe0824fa95e34feaa7c69b4e74b2e}
\pessHexLine{1928c8251710b25f32b3d38d74b550b665acd32eba6ebfcf965fcf8ffd8e8b331f17f3cf8b74737ef4f7bf93939c1f37f8f4c5348b5c8dfd7e80969899a9174c7ee6d5f0abe524b55c0d9ee8a03fac5764267be80f1ba6747ef0bf0f21fddded6784a2a9a32f13f070d316b37235acbe9e1ffe717efdf5767e339be2a1061b5d3dd2c4c1ebcf793f71f8cf8b747bdfa7ccf9a774fb6bab174dccea92a9f3f2a9}
\pessHexLine{a50a963565e06aa1fb6af6bf26dc76b252ad9ef38f50ef099377f5906f66f7f793ecec6fb7b33e5fdc4c1e788109afaf98f8d07f071f785746effcd74fefde7f4018b94bb0c5779835808d92a60d7f3fffd216508a1f3089b391d9deb9e0f44bee0cfd736d23b6b2336c6526a7b46877f8ca6acf0f1c82f777c342f984f73ad4f63fcdee818e0660fff7d96d9dffc6b082a127c77cbf18ecece4981f52c11fee}
\pessHexLine{a78c3974210723ff94107a4fdfec132601e1f9ebc941ab98bfc6d02747fe0c58d77631f3c09fdefdf98fc7f9c0e3af876fb3fae5faf37cb88e133cbf9fed6bd76a10f57af9501b2314fe7a38808162fdf87fbee586e0a1a46fc1aa175f1ffdd0b7c30adbe1a0f99cebd8eff98f87bbd19f57c06471f0fbfbb4587c7d3f5f1c4a1feef8ed6cf9fd4d6ef5e83b6ca19c753cb802cd3e358cbf2316946383a0ad65}
\pessHexLine{0979579cb9d1df39099814fa98f131bf9fbec743fddc467ffd6e36b8aeb4ab7fdb2306ff36ae399ccc271df931fd7674c07bbcc7127f1902e3dd7cb13c3aea7b3ce8d11f7e4837b3ebaf277e0221bb5f2e1eca51e5dc0c3b12339e467c4ce081a3d73ffdfafe4b9a9d1972b56c77c7472c40ddcbf2fb5b78bde30ab6688fea7fd4931f8c3a04eaeb21abe97ef7b09cdf8045de8e8e8002be83b61fb5fcad31df}
\pessHexLine{2e66c7bfcdd38831155c0f98ff7eeab7777777edb68e8ed847eabb3f7e2dd747d572f5f3c020c667e8c4b7580df86958ec5b7c3d330303285b9c7cd0c76f363ae0efc37e6c3b320fc32b7e4c236e69f8f553ab23eaff5dbbbddf58e8b7b30923c695ef60e8c7f586eaf991c71de1eeb0a313b837e4f8f7de1db4f16a13eef8dd8c7b4e6707dde31b9d1df6fd6dfd79fefd115dde1b3671827f98e5b6b83f3768}
\pessHexLine{bef82d2dce89fce1e1fadc473ae6bd77477c98fdbe7c589cfb8af08409c1e2fc9313de2de624ed133e134d6ceabc71ec4fd0b7eb3661603b37759f1a9763cf4b5d91a2a9cf388c3e66d0bbc37e4e77e75ee2679083e34346adfdef5f80938e4efa6a11e508e3d8fa1581accf8ecced0fb3df5bfd713efff50832dbfa6d7f6170ff77228ef159dc1b7864a56533ec43bb991f4136ebb71b8198eb5fd74bb0c71e}
\pessHexLine{e18f6d0efd06ea3e31e64fe9fecb87f9cdfefaf5eab7af19e164fc15076e768462af7ebc5db6cf6df1f4f5c70610271c5b5d1cc6ac36204ec2a6d590ef002066633ffe38ebcb631abcfaf56ab8f53177b1b58e357c8383011f20f30c11f8c0ef7bb0dabaf7d300f70f7fe70e4a5a10388fcdcf7ac81a029f1bb6067687ebacc3a015b1e2eafccfe9f3c1a2f5d6903fa59a6e8e79f2d5cf7fbeadedf73108bb1a}
\pessHexLine{7262b5f260d4180ddb1ef3f80dee4f8e3a58bddc1a31ba8cb7356698933f8edf636d0947ddd57ac4408f3fb57e3de2a857c3fe475bcc4f0dc2c4a6ebd9ff6af5c9c00fc7acde67e0b3239ab93d64fcd7274675fcb556a3de5fcfeeee8e59d8e3efc717deb787fc74d740baeae967fd349f2f477f1c67b14f0386ef734259d6e3f08f13bffef32181d9e04946472ce78b7404840fcc2b5d0f50ff380ff9b898dd}
\pessHexLine{347ae4f15f8e7e86a75f7f9c9dfaf56ad68ef02778859cf2ec9ac8b1acb70c0f06fdf521dd2e1f6e7656678e3eca66e0999fffa37171eae4a0b155c89d415b2b3627c78c52a8ed4188d4bfdedf1dd3a1c751774082bfcfc0564f00a8f5d861a9e6cca36d6dbc0e2965b77b3b43bb63072fffae94f383c6a2f27ad4f78bc57cfcc7013c9d7dbd35fe18d914d81e391a30d6bfafc3c1a9677adc257a9aaf3303f9}
\pessHexLine{38276f7872abe770e05f7ff8f9f480ab2f0019a343568ee15424df1db9fe8a6746ade6edcca0339af0386ada738dc4c7f52052ff56cf2ace1047471cfde3906141fda4e19ff8229fe6cbe152aedb8f2f06ef0d3efbd8c3173e63ceabf939378838e4c3f1b8bd1eb2864f23488d6cf07139fe14b7e0b8d56afb919f868587ebf52ef791df7f1b1ce2f8ad7f7bff055fa82c8f6e223f8dd904fea39e7e77c8891b}
\pessHexLine{3d219d136346b7b477078ce3040c39b231b4f7d3085eda0c18d1eccd8053686833eac47b9cf889eaf0e3fc37dce048a45bff3eb283f289cf7d0a53ae3c0951ccedb1359315b81d59c65ffd386e638fc87846f230f2ebf18f7635fb7cdbead19d87cd4f633376355f1c574cfed0ea895d07183131d3f2ebb780ade3affd38eabb1960c5b27c191f31b694f134e0a7453dfe599f467c6cedfaf480910591a7014f}
\pessHexLine{cbb3879ff7e794077c548f53c3cdcf2353fd3460ede2ce0ea06b7a589e9074986034fcbebb1134a2ecbb83c69e7977d4d883ef8ebaba7ab73de211375e7f1e36aae6b75c6959ef21fe9872bb3e864b8f5f348c6c15172f873dffb7dfa6fb5d339d7addab485f53856bfe0de0154ea7beec2eebe58997dde40ad4f8fa19b7f86eb6587e7d7b84fe5c74fdd1dcbd8977e0caf7c76bb8b87d34fa9cebdf1e64854c}
\pessHexLine{bc0bff7975d79ea3567f7dc8cc826359c39ec94dbcc1a7c6658d03d437f9ea23bc7ee2b557bfa5bb675cf6f7d9a2bde493d173bc1d563731fc3f77c9ca85b778d2ff67bec9de6d5ef230c3ced7011fbae4164fc6f88f87dbf24c75387ea3b7ef11addbf5757addbb1e092097df90cb7e3fb7fb67cfda4fb7edd526eee95e3fa6af7b1955cfbacd8787ebe5ecf9de75f7662fb1f4dd3b5d3de4d50b3efb562f30}
\pessHexLine{94cbbff7116279fc024af9804baedf1edd7f997cd1db77f51fac267bd1c5977caf63b7f9d816370fcb8916bbb9c111403d7ec9fddbb14da633d7ac1de6008a5fe91e8f855bf7cfbdc5b096be9c2f9e7bfdb164898bae9f1e128fdf6040129fdae7d9fdb23dfb2daeda0d06cfcae469bc74da0631975e7435e3fac1f08230ebe5fe4ec3c94b2785f6cdd8e7a8d270ddc00c2ebae2e259e04597aad970d185aaf1}
\pessHexLine{9736c5b55f8a5c77c74f77927bd791bf5dfc7417ccf5de851798e5de951798d2de95fbeb323b172d8629c0fc95b2ce2d7bfbfdbf4e3ddf910bfe32bbbd48c0632cfa383f01448e5c77f5652fc1e5e8059b32ce21065d30fe300d68d205c31a57dacf5e3873e97fb098f7fcf8953f3daf6f8f177cd7ee965f565f70c8159c7ac1ef77e7ef4d0f7066bd6367e8b4e91f863ebedfbfefe52b8c5f71de908e0f27f9}
\pessHexLine{98df9e747963174e011623d77e374b9fb9d47fe9755360d7cea57fbb9d2df7964acf0e3eeb3b8f5ef4dc477b7b6481f9e8452b52f0f6c88adf84e16f8fe6e65f74e1e46919bdc14819c4653799ac3aa37798ec3cf6eef0a95d13843c630eafda91bc99d317e6d9e4899eee6e3fa4c5d02ce6fcc049ae6aedee2f1a3cdd4f9d05548f0387bdcb898e78357693ad34f1828f5366f7e7767b3f41ab56c3263eef7a}
\pessHexLine{f0d14afb53177c68cb54d3329d1dbff642e758fcf1e1935dc2f1cb56c1f6b9179f67f02337586d353cefaab71f66b54ec044a72e86198263fdfecc7b1c96d55f7cf1cb1ee0eaa1f7175efcb2073828e29e72ed456865efda1f5bea975e7396488e5d37d93f8e5d383d428edee1dc22c0d91b7c486531bff8fa297b2de72f7d7bb8bd7ae91d9efd113ec1bc6e5f78e5f31ddb55fbe743bb2de75f9d7b44ef6a5d}
\pessHexLine{ece5ec6d8dfdf3ed68307822d2f76f3fbcfbdbdb550d1c26ed8fb37adbbec2487fb89edd3defda5521f2ec7ef4fb4fbefeedf1b2cb67ddead4b6e5f4bb9cfbaa13ee747d4ab3ce5c7f72cfe4ccb5eb54fd9f7abf6fcfbcc5c7d9bfe6cbe72bc60b27efd406fc944b5fa4d4ab3bbc4089563778d6ecffe9d3d55322c49f6fcbe2390a34dc6328e17c9e126d5d7f7a4b72c20d9eab07bcc54141cb25d7bd3d2c62}
\pessHexLine{bde8f27311e5fc1d5efcea6ff78bab2fba9859e8cffefccf765eab8b0f727a5ea2caa76ef7b249dedcf845ef3bec029fde963e75f9d3cbbc44e5fe3f30ac975cffb899fd824b07a4f292eb9fe371776ef01265f8d4cac36241307650a577c91dee87ad9ce74299dddb3c773e36777889466ceef24c3774509d34f1baf11e1c136ef0f3cf7f7956dc18ae3b5e3d33f1eae77c2d5ef72c1f3d5cc8c319de9de2c7}
\pessHexLine{a7aefee95f6dd1af7793fa2fbcf4ed914e49136ff1922b9f67e3bcf6ea212f596df0bc19fbdb6d394c269e78ed7f724970bf9bca05d75e2dd3e7a9af3c6449addab0f216ef4a79b8011b58b62766f2b88134dcf5d56eba38912873f1dd56d1f4e3c3fd973affedf695eefab840fd5a1339e0fcd79cc455e5cf251ee1fc2d5ff3f178af4b83cab4bb4ef8247ffde1e7b7c7aa52ce8fbec469f0ba0f69f9a5dda4}
\pessHexLine{13b90ae317303def533ba8369f76ed900c74a429dbf8d52797ce8e8e7d4c693bb9a27bfcca2355f453af79b9d4b72fb8f4c2efbfbefa19022f14742e5b686ff861e1e4b9b1eb15f8d3cbc3c7af7cc6075b5ff9631bfae23d47e833a4fdfb9c295dcfb87030b6e75cf79c8fb6c52f2ebcec22857abaea0243ddbd66321e3d72e93326f3e734bb3ead287f5bceae8756874f3cfb4c5afa70c1264fe92c95588d3f}
\pessHexLine{2c61dd1ff20318f6285ede1ab1b6b953797923a3df1ef6869b70d1c7345b4cbae44c5cda1e3cd4a49ccd8f19ae80e77bdce79b36d5bc606858746a5bf0c8c8c755ed2d08f18c8b87a4f967dd6158117f7b625979fca213098cc345b0f2597dd8ea2eb139aae1fe4b52d6fde1bfbff9dfab331a1e7bc67e3372a2c1dbc7e3087b4932145b6b56d5d756a4764919217b2f3c2e3074a0b8686b4ff83996e05ce6e1}
\pessHexLine{0fc2a6589c15c10e87054e10b87acf47a939b858acecd55a6dba36b1195d5354cdb9eea34fbe862cba694d87e84a892164576db6a68850bb8aa7a5ee9ec3f0245427d95a48a605d58ccdb156a9436bd2eb944b2eca0b95650bb647ad72693d24d1548f21061f5df67292d055fbc92799a189d46b7732e6e673d5c61923acb64e5a112dde2d3ad1f15eaef45a74ea5654ab4b973d971e9d3d2773eb4488279145}
\pessHexLine{1b11ab335a94acf031b5ed3e949a4a4cd5f820a46826aa649b931eaf966d5636f65cbb2e901cd33991bbc74a6cdeb4c8948dd75e19ab5cd3360697bb08da78a89231d1742742f4c6a8680b7e113aa696f041127400ba3b4dec53c6cc93609f746ba209d50b5ebb1b199c813e07dfad4931956eb296d06c7cf720a1b8f8498780d92e2207a9e554c1eb032e36727b768a9a2ba3c64456db92f1b6c6aa20db29d9}
\pessHexLine{6a88987da3ad0d263bddac2c2675a9732cde8b3859eefd66929381f6e35d7acf51c2467063df6a09da05e382c5c3c04a3bccb5e0e152ae36d8645311554a8f4fdb27ca7c3a6ae349b08c0a5f2e43748c5d5625bc682d86e41c66dfc9a44429d69be495cd3423dd43963e19d3f1bd8d291305b323d8469179c8a9f15278efa483fec6608a11bd37ef048c5795e2bc094ac9dc5b7052da046fa69dc6bc784cf444}
\pessHexLine{993cf4e349a60a5967877754954e4028582864a4ec8a865ac14c4c7342a65435bea22dc2c82cb4ef41ba285d571365ae4f0ed9e8528381da5e4dad50622853d4dac88657eac1558d1754be688b3785534a4d168ff7874e192744746aaaf1b0cbe093cc0807ab45ae51c03e608ed24be3f11de16b5b819b74d604898080d7374225dd7bb78e1eabc79c4ccc1365aece307992ea9a37da09e7bb54d00da36a84f1}
\pessHexLine{b8a66cf046c9109c504a75e1a85bd59b122adc4677182c82b15315695596f3e4f9258215eee373869f30bac806552d4208d3e19b25fc85f5360701134d3ec115e2a5257d54f0daa6a9affa5491fd2458c0b1c318842da1b762f11c1dea83b954f01c781c2510f562f3baa768954af096b0b4a863aede992ea60b66f6d5c6234a077fcf58030384fb8f0526036f543d22784e1ab1de8428ac6f0ae10d410e52ab}
\pessHexLine{283aa8e07c991a018676829b5715120125f4a254ed3122f6c8526b732dd90a14619ac05f9af2ddc10f03412016e9121ba7bcaa32798e1f9b073dc96d8d3e201a55824acd7704a18ac0a235a32b3447381b6440441508b9105413a29c4f78120b4df07aaadca101c4c61f668017830f182bc29bd7d53a8416b81d18a843b8ebbd0a2d845501604344090c258cf20a621d3ce354835d35e579928ab85993c00de1}
\pessHexLine{738b4074c1ede0174b6ed1840a8c6115d4d7365d52814d17032f1553808a495d6a3313a5ee611853b3c1bf11011c22a6f2c15b286c304901d13823950ec088154ed71604c11ee11e3310954224c253da73520f0eccd9cc7241d40ace4604b7448da92e67d8abcf88e678f7e89a8b1a1a66f039227c17822bfee9141e12982a9c97bc3a7567e313618e7078b6036da608e7ae33f0707711b0530208ca6e8a8ec1}
\pessHexLine{0a82a5a86c83a9010fb7aa80f0805e4f0bdc3eba67839b94d38826c90a5d552b0a9e2a0159174494debaf53e241b23d092d1f04735a90e8702a02374f7cdfb7a5ae4aabfda468100cde0f9aa5219080250492ae24d04302d1d5e518406ab809b97bde9567b56b96582fe6e1110a53f2d6c7388d006b0782d4c297817385a572bb080ceb64232b0b05741e714a2023c32900526e21afe6eaccc350373873245e0}
\pessHexLine{53a79f0d7240dcc40d078019a044c07f505c998d86af2fa1207c273c0afcbc6909df131f5a91eee8286595e77cd14eefa78dea6404e7acb4d41abe1c5817b3e88b57b2c2f1382d40a482f5086d78af884feaa04b0d713d378388ded31499aba4f5a78fd9f05a022602840b6d97b86f2361110a6f8f08d26b02cfb11a966301d684034a04bd518849e077254e91b84bdb54cb5a017e31a4d5d483a8706d2e1b98}
\pessHexLine{9cd07c86a40522754fa1610e24821aded11ac05007bfd4ce84b3bdd399369021d8e2112400a45baed5d90c4b70ba83e89802102cc1628059322241013e35c1da2e8acd00fc866f3f49eacdb6df01dc01d480c6c30574af8a00276d4a59e815803bb08b4f18203a4cd63695ad43584364918015907b0e056e9f13b511e95af75ac3af150033e522102db0171d033c77846baba6035c4387402901c8329c7c86c7}
\pessHexLine{6f112f7a4e7d0e3a106e0c947e3a219c48b85595b208d0d6ae10a17bc27b010109803e60204ba57656950af6042c03b882976e67e46eb7f2db846c989e229c063cc18743ac4244644cf121c07e20d9a584c002f9b144b02c1f35404b10e0e419e4edb4cccdb1571b1f9bb43270b2a5462a67f170da16900431cdf54cecaec044454e56229a383847a8170c0a5a0d0f750e746e9d9db5f1063283092bd863f6f8}
\pessHexLine{90304a97a0a95c65e1ba071861ecf03a985e0468e3456d1a637a244ec9f91cb8de39806b8372c182c005bd974062467ac442d56093b60a87786575c59b69a302a2171c205c5eb41abc09ccc392414d90f9788ad7c607e1061d8e3549d844cdc0541568447a4c2462349ea53ad03880a30866487797aa80754620180d6a7e7666f78e02dba810341f844565448f58e060648300031d31882388a9d2801959b846}
\pessHexLine{80c3026a555497ad6b456802ad9e22774f6b2d500e20750764c5ab72fd08b8a4ca0613045313a0fea0174020512b078e8e19702e5ab0564c3bb8c41977bb4e75d8d825c204a01ec294d5ae3bafba0513a9a5e1e6a186d48a6ebd813b480747852f9025026db321c78e486dce49db9c6cb6899a118e5d824e026f1404e3ce45939a2b57c600e4f94f551ae36634f0761678a7820e6b55b4f6f049a7451eacc671}
\pessHexLine{912229d180147d519936078497628be087d0a8a0c05d40741d508156102d13f034e29d85bbc86770fbd6196b4f126b130c182d081fa4903217c0f3565c0511031c71604900d8a26467b93806a800db253b55f015309333129f0e6adb023fe01a302d5d35c214be9e8243f70e66d034171180a47d311a8a5311c11052002ea1ca1d56921048cebce2ba6fe7664d155e069fc43778e526bab72e43ff420265c04b}
\pessHexLine{3340259a3a0817d8b6012948a61b85ef67251e4dbb49d20eb1d6b05401fdaf501c803d059ed31892617806511bb0c861b6c97743cf499628e9f0a0c2c558155b9a2476f7437ae99d172eb76a80372202a7844337d15267221c80e4ca26bdab6e2d034602efca0647de3c31da19e7ba39bc6ee3cde1b2a33320b35c4f733e937f81148030c3f68573f0765d61f6f1d5a2b160d94d7b40cfe28ae7441f081c3f01}
\pessHexLine{6fb3305f0b9c0a307a2152261cc1b3b7040b0537f11ed803610b18939e3d7530db26c04600f1221ea78b765ae6de317a1b954d008e0a3412f60cfd6c06ee07ef15401e5d05f0c15cb700fe89d7845f0556c6d757dd01b300c7177fe64d0fb5072a0f360ed0082c2e926c8814a0f31530d60704475059c0901e818ae05533be1fbe6e68f0fb169ef718fb393cd06f0bd5c18599ce654980a70a979cc1c5157c19}
\pessHexLine{1c8c01c903fb821c6073d805907b8b204352490b2ead10354fcbda3915708398013cbcb70ddc113121cb02a7da6101c96a4445b063030a5652efcd5a83700d48ad7c85b269b87d68f619992b78b5b145cd751760a62444473002da5132f4e425a60b760ee41fab170053d62622c89814ded4e4062626f299d9dc3e9f701334e097bd171db651422e1ad1c33238204cb6a4aad37000a2bb60e07711560aac0703}
\pessHexLine{9be2027d114796248e1c72b8bdb5e1e054142c0f6e2ea9901c482988071ccfcab382ef88107c52a03af448006f082d202700ce6623eca1ce9623a7a73fcda501be871e8231f728ab06f72e05d3056b84ba4600455073efb89f10011203ccd481e9581963c6b33cd9dfe634c26f764e65dca8259e2cb44e342cb20032c6a4555fb806e961fc190ec4c70e12022a9534447450f8ac43d700a7605ea382d6473b6e}
\pessHexLine{3013222800b4a89aeed376c0a088c8547cee302ba31b0cdae1bfc80685d124c522a60e648e970b22e45141eb54a4cdb20da834504f8d30ac9e382160aa9e33959a37bd0a70c804442c416cb240fc077e3008cab5233a3529cf09dac3da20d84541c7f0c12cf5bf591f7a48409e12b69c011ac0029d30bae3fd1125ac932d78800df89416721f15b73aa9723bc05663f82994505c7577069fbf782154c5471c36}
\pessHexLine{0d2a225a46a40534027e8219078f00e90361f1a89cc7feda5ba42c66058dd05cc10c49042f3cd099d65186c8251529f1d594f70ee3ac108c7e3ae31d338251ed6154d2ce99999bef15b8bf6b2ae24acf167773c2c241fa1ea17988a10554173c18e01e209aaed21704b5d6f030b445352a6e7df0e6268e021f6812ea84f76a5c31a925f9080c84fb0bef7214f853c3a0624c02e205b285cbec36799bab7f7aaf}
\pessHexLine{d5613a9f868df2f7d7f31d2df700dc089bc5b50a8ae01c6e97109a05b0b206564f0e6835c2963bc84a8886510e0430572b811400681f653cdcdd2f172ddd7cc3bebbdfec1c46b189d1da0a9f8aadce728f264409fc48791e2ea9827c804b02913800cf8618062c8210a42528a78278974765ed6bb88101024ac01d04888b01de0f0f6c61bd704c11645a24e0e82445a8c90bfc108809247432f62deab127e7c8}
\pessHexLine{31a69b57c3644803c3c4fb2521635360cb011f4644be4955a0245c34f0d9045733c011b7672a00bdcc00116a44e4dea1a81bdf54332c18d60ab60a2203f6a63a74007c193a316c50c1db2ba003302ead10475d816b2fc07b0a1f6ee3d9f7c41d1eb1ba85e91094c0e8522c088850c2244a17f44611614464693c062499b4ae92fbe281f901b06c501e19f4889e1c3bb075e3405a7488fd7857382b0d2f8f0946}
\pessHexLine{3c4cd61b7845d058a7c0d181f5bc0530c830f180ffd1e083b976a8d388c89de35f37462d8107b9135d648737979ea91315460534623bc28a5630772b8357119f3858e030ebf13cb925c4e8705ad8fa30d90dce0124d515f3d3f0f10186054000545df9e2a1390001bde207172ad405fa0b14db10d0004010bf41934734f4e968da4db024cc35a28a4c628309833306f90456040b05952b9a1a5f99ce2273042b}
\pessHexLine{850fc68b190456ccc10615efc9d93fe876f3c9246c0b4e1cc1ac58092f5ec072a4e5a63e573cab4e41124e560fb207d49824908f2df0c1ca10ce8ec83b7a6ceee6252d5e89eb0730017c995ca3041d2791c3270417a9868b66150e061361071010bc8d00c6ae2364d7b3429f8e25d8ac90652ec6b50aae0d94988c30c0870aa60e336980899807d1a1488866358086088064c237ccacd75b9bc1fb22778ef4dd}
\pessHexLine{722e983ecb1c15b07dd024846346f0de0c021c38b0eb0e7c2602c401c11ae63380bbc2403b289102cd3b2d6deb80e0adb531028c9e11b4a00809ea906a32367b38cf0e88a8e97724a462d681d82d808bb380158046157efbccfbad8f1bde7cc0c4dd045c561ae819d4102004e1ba5601ef0f979315023c178f23b8628f20342e690f760c5bec50b6d3d286f6ff1b3b07ab857e00c909139bae9824e87e37ce39}
\pessHexLine{5ff07e4521222880e11e24bc69310901d5217e1402e4ac4ecada1c4ab03593882cd65987a004240f2004260ecfe9b9acd005e023c241e2fe14c21566dc7a19bd524a948c18afea4979bb455d1bedd49aec1e56188a825c44502003f0b2cc6568054c0258a1610e326b9580d212c840ce60b106c0b58f7ebddd639a37afe8c18bf0921a4626a202128fa0e2dc424168b7a61b8092421f1ac1b712944af980e986}
\pessHexLine{896096a593e3e20e0e7ddecaecb13e111a21b0025a164c18a26976a20568a2b182b93e16e8131a1561380c1e994201062c68fab84c1e21bd41125206c9041940cb8effeae1418090f066b043194042316f018300eb229436190df024110d2d0897ebe36256c7496f2d5f2466b1410e40179097e5625fce30f661733ec0e202583f576734b020b409e0b547951de8beb4e29ca0edbe2f9b9d229854cf25c0647d}
\pessHexLine{c484c1c8b86aa2e1b54c8cca900fe0cbc2cd152341704c34645a06b014512ac57342f797dc105b9b0457c237c0c743b8b5ad61ba426a881640fddd2517414bb952cb0d2a923c28317c0ce05cb2765cded3c9d99b2f47f008cf0442e503e0496a858b0415613719a639c0403474d46489f9d3a0ae605d50a2087e000d8d13640da5671b819e0939c2e76861d61181c1c2d9830dc37f39eba183dc748320bc25b8}
\pessHexLine{81c8ca19a03f66e0395b9b9c209025a31be01ea246f884d3f58944c7833d09c04dc0f54aba0d4d0ab938d7b8e0d4899da4ef502e440b30a2524fc8db3d647ce356c8649426bf07aa0e4cc02995c91bc03fb2e1bf6938702ed50a6900625c09ccf55222790052a14fd8dcc191e51bbb006600c34f41130bc18dc25d03a0486510e99c8edc1e074b61b612bf604aa024dd571049007253db79997bd91bf8645de9}
\pessHexLine{614501dc3a7a425b5b0553dbb845e53590bed406b6e125d416be0e44b346ae8e35f2a531817bc7a96f621fdc5304001392fbdea0f6b837d86be686700c80ec1eda6f819a8000612930d21ae154830037873195d3f2b60e67dfc684dcddf3f05af0c84d822c54d8375c49618a43f41556d37d62c693814c1b4b47d4d5262532dc7c56e2ba49c5d63a804816a1c5f600ca0c92d24c11c264c41d8d19866522c0e3}
\pessHexLine{bf4a124bc4bdd413b342754a1588c29f95b70b260071415a616fd00217b5c5ddbd0abd34f0a4443783efea98518af08a3808d690721100d80815c01af68cb8f926850b9045e271bb073f2129677e23a020fc5b07ac00e414c50a59930c20b45ce0f178a1ee98e480d851cb5949abc285cd8e5a85d382bbca0141483bdf93870a20e0c05d1a267d02ac3119bb8023f48c48c43d14440f919936dce269793b7928}
\pessHexLine{0a571b6b7d96705291bb1e000b9838981d383c50b62ec0bea0b302944874d1b99f10b8d40fcd09e3716f2d6a3886622b61a17607460cdd2898351222a6883ac2dc38ecfc460143037cf1e4653103d1547874af0cfe7715a7850d59441bfb760a7119ca45c59088e3b2833254786ec086600dd86363868d62367407c906a2d552592586cdbb71b7b91276e03381519234b242b50af37e9dd750321d8ca0c3ee49}
\pessHexLine{833e4b2eda801315675bf60874009d016c41c931a2fe28eea7a187f8e2eb9ec589981159bc01906e1e9f4e23187ad254ab8352d52647b08dfbe3b5a037dc6502542b1a2a5c6a90eab4d061b777376d49561fe091aac60c89d8444094800f85cbf6a1aaa8016b117d109b10770c7858ea0126ae99b989cf5ccea8cba3a7de7814a12594c0723755823027d09d64e85b3a932f10de33b711bce3f6b666f68d53a9}
\pessHexLine{02bfe96e432b6726f5ef6df6f9cb723b631e9ea1940171a5426424c07155eb0431cc12c73723bdade0cbcc7f3670a10d98c200e0bb80f03f226e30029ecbb8ad2f7ad8c446280553045c8a1016ed50e65108d42a735e018a40282c1787416f4303b966469f02dcefa7643d9d20b659d4511e984ec07114d7227009975c54a0d0e211cd8471c178f84f4440b84840a694f015f1c241e8a4462c6ff768f96fb730}
\pessHexLine{52490a3eca04685fe88969ff5c65d659340f8a8970064aa6149068817baba0cd868983b682bc68c4053951de218cc043a7c8dc11a56ce07e32d33914ee881785610b6143203034099408962a9405e965e264c57c473f51f063b7c3adb5762d0d6b8170a30e51a616296b752cd97108ea303fed9955c78a0fd84a842fe8f8c8204982b87ea2dcddc589aa1b794bc37377386c10cd1c04b84f94cc7a2b8432c08b}
\pessHexLine{4c10328068f00841894ccb375c5ab36a8ad01df3274fa7fb87f3af1efe1f304936444107b70d308178cfb442c1b422e6b4e82241950a0088e75aa90a9304eec68c86c813b97e0c2c06380da010a9a9f8636dcc0149b5390d3841caa4c124147408b3dac1403adc7f9d2272c3e677df16a82c552a0ef3dd146ea94512e0a22cad30bd2072322723069941d7d4509700571060c0a6d796a78966cf948d5760e297}
\pessHexLine{01d34d8efc36c27eaa418c47b087478d40da3015a835dd3cbe8165ae1f3008b7049a409c9e26f21ede6f4ba8456000d27011410bbe2880c330d3034a849885a8058cef728593076d0267047302ce68f8aa450357e949eff9fd6dfd79fefd16c6314d70a9ce3857041c5d26172502ae390fcb92c035f00d3049ae6900c4da402e9ec1e70098459bf45d8f24c032d93c244b63311deea7c31d5683e8d4fa90b410}
\pessHexLine{15d7283bf71152465c099d750e2144ba4d37697e7f98e5b6b5e917c1dd92024d21b6e2ba3a104925770c8055a661061a8d2a92233703a7c91505d50af308f1d7492ffac37cf15bda5ad56bbc3d988def1dcf9f81140bb7fb86b85219af03623714a74295254b8404661e1302e4e71121a6bde6c3f5c6fd01a3b1b42da42c01d9807c0c97cef1457304b79120531d5f57d595b7674963ab4ed692594518f52481}
\pessHexLine{db2b51dc4bc2f455dfb8f71041f3258b3b40f459321301d043f1304c861dba3a2efe19155a08a56520b229f23ecc7e5f6e6fa0051822d79810c4a42eca205e3b4b3f5e558fc00646142f98e60cf06e61bccd59d23be781240cc2d114991fd322ddb4e5b6fe0cecdb7b7a2084116784aaa068f0a7882c9a35670821d502bb32d6810b79c04a10388b4785fb506592d845bb5bcc9911bfe300b5f5b893061bd660}
\pessHexLine{a7f06a16540186631cc2a797dc686d2e1426bf016c81bb22c08788601ae0a2939ae41808320fed14048a5bffc04360a64cc228c5eb54a0a9c0d60e6fedb91c2084d3a03d0a2107262d80cb624640005d982a79dda47d93809b829004c811682009abb36acc5d8078cf5d30a8909151360394cfed21706911f0578844ac1753c56e614e986062d6bbc9dcaf29acd991dcbd964a0a0590e8e19410cee0f59ace2c}
\pessHexLine{a954b6732fa9776e08d6495af5a9fda3ede2c10ceb017af5999533400fc6e9d295476c95de5a96bce6a2997b83602092b64501c678e674b7dc649834bfabc4c623dfd676c04ee5582fe286dc1e988e734a580fa88b0f0f2ce56cb7986de01baedb89dcb3ebf8fe16314f4d96bd0db7e1e993a8f079082dc984447ace0534ccbd4cb168167803b32607061d7cc57f02c2211a23d04a7c88490eeae774b7b5dd4e}
\pessHexLine{3c0b3b0188063aea51711327b216a9b21e070ad5c210c2a5ca65c8f2928803aa6b4c8cc05f26095cccb66af902a2b191800f6079b8375833774ee0aee07ba1c2194aa6104b43480d7602d6648b0fc3fa0fe88e3c65acdbc8be82f4038728004bc19a31879712955093cb120504c2c79a5330ca024bc03a8b03dcada0da701998e71362fefe657edd7657277280f5596003017ad5b936617c68547e78f90e30e0}
\pessHexLine{a143b0f8d61163a585094681610a5389183b226c55fbb39fe1973161a07b2c1e162cb26fd04b92d9ce654d2efc70cd031f8fa5e88dd5ebb01100220f3b0c20c2ee94acf599cfdb7597565ab22e19e14ca38329c61ee0e81b3c2e104962163057b112aba9e10d5556dc962856f8e0f4715943df841fe7f35fb776bbdb502d60483330713d27c42a13807f00da616599bb8c900305f09169f1210f35b4ac4602db}
\pessHexLine{0ee725ed94ceda980d6cb957aeecb0c61240b5945e44054c878b9440e980c7b28b6a24880174c7b01c5b1a625027ce4ae33ed8118fe2a3ac605c85ecb840d9b361be2d8b9d81d687f410c1b54d725a59451640732cfec7f349a0f63649ec7e5d13b3d72b0b7bbae662582e0dbed2aac4d5e1cac28121a30a16c93525b0b1c4a4697c48e6a74735b67e3c08fdd06ee65b3b8b64510e77814a40f725a3a2e18267}
\pessHexLine{ea51030b5b212d880ae2b3b2a0f02081c30a88ca1e1143da3cf60d57fabf978ac1e2327878c7854eebb8975e7b07708cb6b0721d8c43b2b6136807530a0a1998da0fbf0a506eb9ce7a52d6ba7c7e07905b3d641f192993eda05500890df82a7aa732f86414b40c3e952ccd09f811036f00020671f8e2238cf28f6d0e14b598952312adc3d7694c5b280eac3960eea032ca811883b2f7a68a289135b8024e1154}
\pessHexLine{1618480099eb1e6c8a716c73e34fe9fecb87f9cd4ec3098416e6fc806dc397c093a4c2f59c0a8001f2a3e0af24e814be6367f227dc09bc1810c75049d1bd37231ee54f5ff36276cc081ad50cc45b57c78ae20afd6672793239182edbc55c02005aad0edcb280ab323d90492f4c73eb230b4a43a6f07e894225f808ce818b55cb8e0e854c105c184c0a66c5727c4e199019983917c6ade3128bf1307a1bc498a8}
\pessHexLine{db65fbdc169b3347374b6560bf8d2bdca49c5cd997ccc709f088565659c88e257da8607dbc204c835b0507b208e9656ccb742d8e3b4407b5d341c4ee0b4c206956c9c0a63167d521c89498ba039590746560590a53c08c210bd0027e1e756721e57189abecbca31bb4560ac0ace484303a65c785a9c8f442b25dc1be072532e145838f62028b62867411d90130b1f0cd9c12f8ddfc667bfb121e8a99b85a0b27}
\pessHexLine{7b4204835f66fd8785ca633a7d5755c067e3b3290bf3030a0a98f108ca0f08a8c6b8e14ad48fb3bedc465d4c9c02804294691d6cc89be88d623d095c3f62b4ca91259fa100f3826b408301fb58fdc28a1de65a9e9275354ce236412b21831a4029b8b594b875c7952e0113a8dc7b856c38450d1eec111588f9106401c610b0b4f03086e3d2b6ea3d075fb9b54b23c0494c8667e8d001c4a0ced52f094ee42462}
\pessHexLine{3a8448fc8129fa7094161273c64793b039444439f2cd3ee05b8da4c931b39039bc25c3aea91b6043d016845ac431a61bf55528c2ebc0af1878cb92c9572ad736fc589adc07469cdd96051674ab42ed35b3590b177bb87dddd81f066e4a742e4e29065aae7b83893339d9cb9a31b90950239e13b4eab0bed9f90d08de115a0057548b77804522097c3a0016444c0459cc5fe9355b655a03c7d6f0235e58836f99}
\pessHexLine{eb88b1ad1b56310569dfbab909d4429211fe18d19b8b5c089570289826189a0b600364bb84af327aa68f0ac77c655035209a7652e03a61e7406854913587f87e8060a14469e1872b0b640a6bf599f425b9d05413e269f5a08351ca506aaca56929fd49a1eb8dfcbdae08d037d0800a9a0eb4039a0e0b06dee20e33911d68872f4c791f2a2bc09e7b07fb82f70ebd0c29f6232b4fab145c36a4f9397dde6d2782}
\pessHexLine{9b07a6a1696ed8b85a33be64655d30239b002669ac472ee0edc5b1569935b3ae21702032753d96f6bb12f827f8ff9b9d352e2b5cb11671bc7b01c6c1fcee000edbb9c5277570b1c23b3a4207bc37086e0e0aa00c013822c867794ad89f7940e17e528b2d802300c8095c1290c537cf960109a10f240ed12631f7977525b9a9c4f646f8bfc0947e9662e0594f091c2bd8673321501fb0d1ee115023d822372a10}
\pessHexLine{c7638758f0d988f706b207a56b0ee0d7b8d60b3b4f20422b1dcecbdc4fff6d3a31259bd08fabdc8cf198e01a987c21596b0d0e528aa90ab6c37a0cd6c801be15ee4514354618b6253ef564dc4a7fd70065cab3db00a20297eab489cc3c09191f5565e0cd9ec0b7ac51c32e928bc1f90a9c9482b0499c97b9db20406b09cae3ac8eecca0170610b9446270bb30074722c3a5406c1ce4224987313acdc852b8aa0}
\pessHexLine{294d9f549d91ca6ec46fd1aad5b0ea22354bd6d9c60de658a9b18ead67428a707ec01b968151f89ab9206b521a4d035e491c6cf08f3b0d10b8b54634d1958dec0d2242ac0e5016feb5b3e94bf4129a45f282378703b0cc98227e01c5d0e2a41daeb1e06e330b98af64f94cf3c02e823c47680ba3268c29aca2322917574d8ed44f8443c6dbce5e10d6f778f2fbad2a333eb57ebdb784a5226bc9816ae16d7af0}
\pessHexLine{08c12c94f0acc3432c016283a6c09139892f0664c83e2cf887c85d0eddedfa29a1ffa32de6c74402b77b3f2c5a1ba510259c50c25bd022e8a8722025c08b4c21ad001e437b2c28b05795ce089164ec2b3e1dcef8445b369641ac3434073106e45a6935e030102dd69619bc740f7067a2ba9640f8b8965ed8f685bbfb54de11892b1d1daa00f63006b49c68d3216644afe0b59872cc1e7d49422e6698b565c0a4}
\pessHexLine{ca80c632f3198c5bb29d5e20191e0b53db02b7cc3e07b6346c1d10dacb064be78a9b8344f65e0240f54085c9926c26aec8c0340c82228024746cab8bcd71594fd9b23baa0af7ef987b22d80d8e8b2a3168d0e90067192b9be3c4d60dc23357224d116c5684e8510437815cd5a765bebf9edddd6de35f927db66624f9c15791503b9181af73060897ec3f57231bd5e1ce9d7b9a99a5ff9d918a3d245c3c2ded48}
\pessHexLine{63a0a4874a85ca67c77d7448ec2ea5ab9605b703916f980066b162a21beb474b859500fe6bcda5407752e0708eec6dddd3187812dc3b4553c9751161031bfbb17b252c436703c39339d0994b67a296810da2f00b0b0f885e4f8afc349f6f11eace0a0ab03a02888ae8131a1c38c89e678e5c0053cd9dfbf9ac7434b5b23815647bd8a000860a569e147598fb8fbb0378c21fc2578b02206ac05a585f8d4f082c}
\pessHexLine{a399418180ccbe43249ba5423b13d7289341c01c4b76791237f8d1c3608858c37a97881081d99106ae858b851d6a880009200c1350082689b5ba1686c22a790044662923ca9cb6c0abc656c19b354f7c2e9fa377e0f235096e5e07a80ec247a6f3320a5fcdea5e224221187e3440595cbd4839d3219c79c37f3ea445e317dc82fa91a910083d609fae70dad85a0f26de6c189af120388484f8c774012ec8c242}
\pessHexLine{a1e5dc36c4ec9e91b79c2fd256725421cd33de92518b0403807d376f992984385e8c866fd591198feccf08dcedb8ce9bf0cedcd38b23be73c8d14dd743b2d96e3e22907db02225f8fdee3d375e3d9c0dc445d00a6798ffab58b3c8ee2789797b5e2605ea88e05971e9083d63dfe7c6d5a5cde2446fc1730b01901661557a26f108af1080ac0c0eb1103aca7fc306f0be119ae1c07c11291aded79a337276dca5}
\pessHexLine{7716283388ea11c148f2d8dd03711e3a022f5d2c583abe8c052a33806f059c3ec3d218043370f658d2ea93ac1f67dbae390cdb20ba4ad7aa8af81278172e3be2bf9580c90354a28716a921d8706745d4004a1d55ea78bd7646d6d5ac6de5c6fad2e04a221bcf328393a40504240b1050043a8b89ed303a01af2f59fbc3520aa6d102157bb62b1463c2e6b87276cd0c8bb26e8cbac500956dec9791986b9b24b8}
\pessHexLine{2b5bbd464c27ec8b9b9a99cda3589d28a202f706b94ea4a46dd86c1d71948fbd90b7eb30773e614768e9b630e3de5135145d08482da7ba31699dcd780072c13b118dc16db821c83c2256d31a1bce89dd11d6e0e213cb6c5c2a609a5017074db50061d041c7b2940833036762bb4596fb059050ce0470bc57639b501b61ffd158e8bcfb7e098c2ce7d65db66cf451d8b7d264017c0fa702370cef3694d487d665}
\pessHexLine{d5609ee0686034f0068929c1a7451e6d41813000b7cc2c623feca4596b55543562f61a58b5a9c06c15b0bb419314e0466479aa8c0a2f2d0138c469915bb5999bedcb9eac0792667d8832b07ca9a995de418fbd2c080d245f41b22a47224ce13bd421159a5b04700ce7251e24b4423b2c021d5423816773352824f84f090a2ce85924a200a261064902a34178841946843d213ac6b6745e248fd8bbbfdb4968e3}
\pessHexLine{ea59e37eaf0c80150c4245d38fe31d3598a6a945380b1d6360ea98dc5e42202f4ef048204ca765dedd2de6bfcf6ec0940e89364002e60a8e192c968db66367b5ba2f4136f6e0d20e502272d3c3974171c0ec9d80790094238cd4d356329451ee7f521600001d598032f609e1b62fd0a1c46c4b5715d83d0c97f967c935046416305636dfb0f8a6f8bae6f427ddea92fc7428d75659bb065657f892ec48a94d63}
\pessHexLine{770f76abcabd17b0462009f0b3d4584182b7c51f2a2822c806b07711aa9d913cac7fbd2b3bfd153520918b39b1a8c3022f1a76de502089f034f0049d6d56b9be985532d46dc8ce8e89ee3e01c2853245e4c12e858a8ebb7c50581801605537da0f592a2a146e22e17fe34346b875e8351322007b226bfdd99344c79332bf5f2cb6ba40238413cb63fee07e00dc3b40a20fe4bfbe01a62106b3961a132b2a3c23}
\pessHexLine{50167d8602af622b03674febed6a0bf9488b98a1081d84cf32f5bb7215381338c1c3976e87b47aae6a803726036ec5461d4c181429605a606927853e1e5f72a4c55864f00a91cb22158262431849b015d144c1bcb238b591d9f5da349bc90b701a907d0435e09c3c96b9b7967bb0cc07b8d122f0071059316061da0644ee5a3b1022b09ac413b08ba2659f7c0fc506e0f752c23b59529f3146b396b65e76dbf9}
\pessHexLine{961ac6951437746171ccd18f024e877bfddcc4002b36be0d5f95fbcd05d62b3b695e731561d5d6d36af3d8caf1b0ad0a48b073504186ac240c976a1165b87c0a3f0c52a73a375c15c88d14a5c165547c07151b2b2aa4d0668a587ec6dd979506f627d9a32656901dd61337af618f4de0fd9905818701b509c45bd41d4003b85d203cb8a66e4e47b2f1e68a2d80f8b22023422c6b7fe105e10d9b64ab6f0bbf90}
\pessHexLine{7becad813116830fe1e1f2d97fa5f4c6558d902788e521294f9612fad0caac4149053b39b23b07fc0c101e374ad90415ecbb81eb35cdbeb96053895e8afd5e30ce4e1077f565d6b7ab6a24888c6ed5d614c0b47d010661fd550657e53a296bf50cbc20be2dd789b380968190236aab08453e2d7045778eed6cb05d2d8b734becec9102b01544d2c022165ec2315570483f8097e02368449c2a01652abe3acb35}
\pessHexLine{f514b96b6fbbd5744c7958409135b0e7a8c8e086926d3914200a1815db03c51241279d637c4d4a3133c9722bc782834d91b9b2d3ad6dc50413c5a7e18a4347ec0f8d1da511a09857cfdc768f886240c2e01a0448a572195622f118e0f066d26bee4793c41427e675402aeeac005a1d6027b87a33f0e22a3beed9e35386c00d70d73c9bb065561c7580083949e6410f6feecd622aa36f6c4854591425b961e232}
\pessHexLine{e4b2bc1c918de5c782ad660945a5e2520f303ec09a6d9384eeae54d7ae0453570dbe1af34860efdee90ef25a155bf80222c0cd3b265bb28b05224ec51c43c543507061a755974530c7ba9dd1f82da826dbdeb3aa0ee6019f0fb8a70a1097b2a060b8bd83e626e6d4011116260c19c4ea50da19ac39ac8fef2f5ac1d1e6cea339a0989ae7b7187070b85b2de2d0859dd5c9aa82482740f66c8486438ad1491e1c}
\pessHexLine{a2ca69b8b76ad2b54b1910822b8b84e1d88a86eaf04803046907fcd125bcae4be0ba882e781905870862c2332aaa0e46b334d49f14b8edeb84910154071e600053959d45212c824b1bdc90df0bf7837622360f5cb43696fd30af089eef0c84fe345f1d68c4666787ad7100e2e0cef02175428450492ae82b3e20cba40c94c543a9e0e82d0cb167ae7b70713c5ad6c54a3c649b24fa5079e0c63a34330250ba00}
\pessHexLine{4e2d3382a5aaacc04882fc937bcb51b15530fb2583a8c4681b90a025a048a703f6e0d7f7a13b882dcc002816bed6415d599fc83e38854be3f0f0ac48adeca20bde9d986fd7b852e9e07abc27263c2d71b0c77d91d1305b5e33db048f2d45e066bf09045600b6803d105773525926b85fa02d20a48c9f5927e3423d2392bb631f76771ee06efa704a0be82b7096482c77f520593417a51dbb857576d2171633ac}
\pessHexLine{ac2708cb255acf0d6c7bdadfadb756f7f6ab3d543f0a2e507331533ad7b597b9e46ee00a14db40707b1ac1ac208e1bf8739618d15a80f4e2282f61bef56323b163797c088122c367f200a01ee9d92508bc10027c530ff98a1d1f4e240704c11263369796999ba4ec4c57f4b8d455afafad267ddcc60d5c09b11541a2558f888f5935713891019035c27bb3cca50c9b9f5ca84c18c8ef6bc7b4e6d36015e97add}
\pessHexLine{b47fa3303e34c7a3263cb4ddb6c4c458f2d986c9f4f4665e8039470a4d8adbcbb6e5a605939d3019258d49fb6da0ee0793080050d87e8af5bcf0e40022d9156e18555ff14d75806fd04c89f1acfd687820cc26f4d51b206add47a5bdff9278e4f0615bf9569a0b9aa96b43e3ba8cff0bc00302923cb09563aaae494df01c130f32d99264568541c802dab56d5ce2665b65679dc909c5725400e20e13b0852baa}
\pessHexLine{965d08f01d01a88091b924a11cbcb8d6cc65719859ab78dc53c3cb4f1278f09212efd204f31e4334cc680d892583005886cb2d20398c155c21a9029400645748a56c971eb1d2b951994f3b8dfb121dbe0f1bbb838cb0d7022cd94148e42e874d033381a24a96fa641633238ab2449c590e029631b6270789c70f07f0c4635db21577823f891dd05f193d3417565c29046f6751960a702d952b403d32a7162123}
\pessHexLine{963c56c3ff24ee704fc77051392252f9ec00222bc83368a4494c4226b14dbd3003a6037928186316e0b73ca426abe8b9553f2a70bfe568d2345ba75801dd33fb99c3834044ccf02aa038009235e6a2b93a1ab9832405cb1c92667a934d6705ededa5b2504278473004bcc2163daa05c9edcc9a306b2c543489fd64c0d47387fac03f283c1d9bbc2823da39717bf809be0fd108c43106266f23de405818d21bbc}
\pessHexLine{d2bafbc88e2416518b277c792888d41d18a770c1c294b36f776c6f3333d50e70b47319801bd480a8a0e4f89aac7b10c04b7859703cb815e710b1109ed85bcd709d2de5b1c6741b99fbba89bb3a3616c7a45aa15881182ac020827982e3e78630e807eb100c65221c2728a9b5910d4a30b16254de819573c92811d16316e182b9e8d7d872b43a406fa87d2bd2b1f2d6b22a270b9038e00927349b60963e3e990c}
\pessHexLine{774f87383fbd16bb99c399f9808f021f29bacd0dc00ddf52e0ee1ada0e6b573034a00700643c81d64c3464fa0ac0f849697bfd1925f0107713038b1159be85f9e3e27c77a141d309bf45af915de11c8bdd255b7d734b0e4e4184b11e0c9fa88bc7b2258a6f82a91f88a0be0d0530d05066b43aab3bb375250b2283e30b3135cde205613311c652d946feb8b81513e4bedfed765d1e1bb099649a51d954902f00}
\pessHexLine{b3c823404c47a4817d09382d5dbb60f3aa04a8063f6a85a8400f80a4666c7b7195eeb2d7cacc2761e19764197816447251884a63245e0c5c022edf58006e68a3d7d2946c193434a006bb56e553a20ef1340f5ea9003c3cf0125a8179033360b5751d5ac0b34921209fe1f91e916b1c706f2608ae4136c7b5ba53d23eb51953ebb66991663b69936c67fb1bd6d846961556f0d76255ac80ea98c2d67c67566f63}
\pessHexLine{b5037836c4034c8d25e3af64ed3a7eb62a0795ad19cc8a9fae63c6281208c129019f15f135014b22cbbbc1a45361ce4d04ae514387ef1149b3cfb7adee74d4abf00f08c66148da6633b62e5d2c5cc4e7099bc3a9224a45c7eaf5ae616a91c7d6b9d5618d2a8e558d6f04ed7b0f46ff4632ebb96e1510a54014122b7b2bbb64446dd99bd70d5bde7568cdec9483cfd28daaa847d65faee68b5df8d3985019732b}
\pessHexLine{5d802a86ceecedccf6363032b00f7c31f6a6017b675bcb043acf0c1d0122ef408ce2d8ee25c5b47aa49b1ea2bf2c2c60cdc34e6d606971a9c6b170d0b782b0052467591a0e775f0052bacc3a7700af61497f84d481e8707776f9f5db45ba3d3033c9f6868eed82e0f06d1743dbba5835703340a6e19913c1a8501d708fee8ab9dcba0017817359e9c756cf9e647e37bbbf4bcbadb3d22c8f55897940e2a270f1}
\pessHexLine{33328260d28033ad2f4e646a25bbff82e222dc060187c2b32c153cce58efc52779fb056e16589f7c2d6a472fa4339be5b37742544cc36b6c5e985b87cbeae4a9ec9ec1fd4d10794f2fd3ce88fb695177030dfbfff16841a83702b20130a84580a416070f08ea8878c986ae882f4db0829bfb34368039a43434d43c23ef636b3b159e6cad18d83209ce5699381c54cb5514c16348b950a89c64c21a4934974444}
\pessHexLine{608b1ef675d0f05f6325ad1b717b257cc3b9263e47c55ed0f826885c7a90c08530a6e93037c1561ef4c02ef75c940335779d1b862ef4730afad4c2650b7315c17e8725d0b2a8712e18b0608437e86be5df944d65e8bbcd22525005d6de8861931bdf60049aff9cf2b0135b7753b9053bba41af315b80702ce1b3ac08301a9a0174c9669d35052ec181409ae114349e8d66996f8ee8ddce09db736256f0d41b38}
\pessHexLine{7b363a84bd1b8d700c825703d31c650357045689e4048979a5ec6602eb503c03c58feae693b8f5b2c3d6b94709f6cb36217938b30f4e0d3a188327a18cd545267703ef49680dfba2f20418205b003c76a618ab81d917474afeb095966b0a627766e90e0fff6043a1ee13cbfa12f3311238a51c96037dd00eff5f240f3d105054834808fc7946eade498cc054d62a767d4fdcb992dc51b7003ec0eab265204a50}
\pessHexLine{73c9035580f6e8cf86f3e01a607773ac1b1e31bfdd46a47b700f413333be80d518d83d50a472abfee5ac56c9c4e7781da55d0140aab631d5ab83d4a5466aedc31491870cd20f75b8959b0b9d5da83c773af00f6e71c0186b07800dc5d1c3c0ab7311b4e15716c55adbe51499fbea03881c1d105dced087c21ea82e0c34470ad7112b24d7ae61a1c6ea000e824906a2e082a0c0371175d27b5e5dbddb521c9838}
\pessHexLine{0336cf5911ce1b2e49d7caa5f90c00a6a463f408dc78c15b559b249c8c96551348d52381627380fad060767ecbbac5758fee1fe12dae0fb241a04911f0dfb10f377b94803a6678cec80a502e3d76a6bcc068baf56c451d98b0db0ccf9ad4814bea131f6190db2a1e65391c6df3cdb7e97e9b542380f4d4628c8e895fa04c09b08aad047878ad629b31e730c73c7e4211f5b3ef7503c44cf834ad97673fc58999}
\pessHexLine{21bd90cccd719527dc6416e6820e00bb060d878d0fc5bc156e860bf0603630671d90d76ce769a57df6ccacd3cbaef9b7f962019ab7854133d9a866e56c17022c416406e0e4cd70362b743405b0af065007cb908c205017d3acea518be45ee199d625495bb4939d9a02e20980b804ceb03d0004f496a4720ca3c3d18b20b4d05d3090ce1e87781a098f6500effc2b3cd2d54dda6a59d39825dfb962e80c4f1a46}
\pessHexLine{6cd1f4109ef9be89d1856e98a61c5727a80f7b6220950087e0c6e9b90ff4dd6cb1fcfacd7e72a00466ed36d8c2653d9e740cd8d279426d6711a3e2d1e2d02eb63a60bb6a9ea6cbfe33f40ac03dcdbef0690e0f68b616ce545b1e49cf4eea1d20a75589505c9ce53192dc0933601e30743c5e55adb2b929101e931ccb11763bf179d855e8e33588dbee618c0682118bd9ce482b93e16312cf58802a157629671e}
\pessHexLine{23db88dbd001d10d212073511adb0dc3f6d5ab3ccd37bb876d0970789ec7c04c62e5d91494cddde06f86a217c1ed51c02790f2ca7de70c951aaa0ad886d81b959f6df7fce7d55ddb728a70c5d008a68dd6a171af1af248a36223cf82f86b9a540121af67906b59aa6ceccbeca4e4641de99533f141fefa90796aefec66afeb2ceb5badccc0c46c5caf54835680d4b317894b422066aae8879324b9505699069b}
\pessHexLine{ed7098b0c4b3eae73ecea7c6229add5dd7c0ea4ad6ab71a7bc12db98c456dbf837585be109bc8ae7e8b15ba7147037e09b5a2344474d85b2cf7f96fdac7e05c88af96753f29200c50268b290e43fa297662dab4bd8db9f21be207c39c7c6152c59e466517cf647bafa2d6d3503095ccfe820625df15828f6c2820207c3eef83e876e0d02856bd5c7e1d855100d2b942c8ac72137f16c1ffcf7d9a21d1ab59430}
\pessHexLine{2109be89c0ecb9441e013d0bb38e5ac3ecf4c0134d40113b4f6fb1dcd556e0cb43171943a37af6d300677d3354e163f87f6e2543599fa0b2c5e15f5005b6a1ac4d6601e42f61ce4c4807828f3c3dcb04c6279e5dc0ac072033215a482f7da0a738b5fdcdcc2a199c3d8b45e1996f4625b6f284a753f89408a75c3b102225a15c705cd0427c07ee024a93f1f9a17cffa1b6270a9841611a0c6685d54531807923}
\pessHexLine{2c92fc828e16f6a9ea6c32cd3c23040ecd90605ae72196521f4b33bae89986fe90bbf956787fe07a983618361bd868270cb73dac94a9332d8fdbd5808426b08f730477f6dccab681076df5265ef4404f01fd1f0fb7bbf58235c96c811a5c65631a192d4f2ed0600a6cc12778426ac1e38099e912aa072dd4f08fa501bfc20914995ff7b1be799f6e4bbbbede6bc0927d48cda506fb373c6a24730b30b0021c8c}
\pessHexLine{26dae1d48faa14013e903c8c2fc12e6504830bc074e5959ff16013a62358d143b17b0fd7765a62cb0dcb620d04b2c4831d0149781e3bad92c8a8568df9a63fb742bfc2e3b118f4e7b6b314daf97f304301e21cb2cd3ce2cac07741fb343c184b31d94a0664d727965535d615f1b86eeeaabc6cca7eba6de30ac705d70adf5db939e687f61e923564acc5c1e465b0230f7492403b58a84383a9ecac577490ec46}
\pessHexLine{fd3a4ff663faba7dd4a30ec175b68a569a8756cbcca69a0cc95073c91ec3dc22d5c0bf4c23e16e8607deecc5002eb0e3e12b3dd48787ebe56c1f7533634d259786c320c0e8b3037682078dd2490462c048c05ba03aee2b2106381671224e41efa0fa2004aff368876841f24417000346e056e1673b5ba70806e7a1d496abb78d73a8781845c107c7a4f234b0caa48e235b9dcf7aaeab87bcfa945b79fc12cea2}
\pessHexLine{e900ee48f65f92b23c2e2043a524ccb4f9ce967d407b82d5308675fc8ec7610c67b219ff32d5df0e4125062e843b255c676f25f669e4f9c008863c6448939e5466ddb2788125a8013099bd6d581e9ab47ad1831c78845cd84fbbd3b3b3a507bb96470f00050a9298cfc71385109f7d6b3ca086cdcc81bb0c6bbbade6a9a7173ecd7e7258069ce6fe188092e45e630194738e05f7e0af119c9f19ecd4eb507816}
\pessHexLine{b993782e25b92661a23bd693efb878cec0073cc0f537873d9aaacf86c73a8a0c6144ac90e67384df66ce63566caecb93c995d03c8c158119cccd14169801814f8696471ee19b77f51ff3d916ae042c633b5497a81bdc3f4f3c66d275cf3319a024117e1b20177a93291fdf04308a27acd0f44b7e85473962d15a3469756812da617a85cdfad5192ea259180ecc49b31cdc75c4acde7c823e05352cdf58c722a4}
\pessHexLine{173cd4c7b6b87958ee467d702d76b7503e6ba5d9354987ce72fca0bc57117cac181ef3079a18a0b99a5bdb1e61c2b36205e0405cfc38fb9b516ce5955b81a3cd0680c2c518b9be5f86c503f8fe6659bea32d977761be707d817d6c60363c98d79b0b1ee0fe9ba32db704dc46b63a195250c1eeb94af0486215b26771804314c56b2ba649c0df72870acecdb2da43f088b04b9f600da4876d966f464e694ac148}
\pessHexLine{4d94ece8541163e044a2f0c391533ac2e5012e5618363c1cb45a7a9e8a1e59185dbd4ee9854f341fce98d85ee2302c7aad9dbb594a5adbbb091e408bc7a7a5a1afce501c037561f3f7d4ead0dc1a411cb8c8baeceb8b1e68e836b09cef1ca5281a4f28a92c1707181cb211140ffa6663745045b6006173ed2a135448b2f9341b25d78249d52ffb60070dffa3f5ec68edd881801bf742199eec964c61dbcbd861}
\pessHexLine{3c85eb3c2dea6280092bfb7d2280b378bb77a75ef63407649a4786790f9095f025baceec139a003cabd064a7a947cfc242a55893aea9d4ecea085609bfe840d75ef438c34ad0a7f67976bfdc32f13e9483c3b972e312d3a5e0d2785e622b3ccdc6e7a1d38e114cab438c2a3c4f8ba569f88ee095aeb5173dd255bbc1e059d9eac6d83c37d0cd5096073f06fd304e3120699e191f353b28011677f00c2bd96552}
\pessHexLine{c00766c943914183e4458f73a0bcba435883444c4565baaa4ac2b2cf886d197012be85a738b0b7732f3c2cb99664a0ec4226aed4b9cb6c7b9882834708ca302d8907291acd8d63e75232949b62ca2c8742b804662b3c318a8d873cb86060b306664bc6cb54e46ac6fcc44131005b96bb5d27e03f791e6aaf4c96631bce0cb96c488f976dde4563190c1a7cb26027989a0497379de48ed6a5a6b3b3980284c866}
\pessHexLine{cb816e5635ab323bf7b169656ddcc76b2c0e0719d6440c4d9bce73c565a83cfe488191f78b251f75ab60d05521d2676b93e1e975f0eed113f22bb0a25c79beb8c3276929b2682107e6d2b0f11f0fb9322d5efe14c3ced5568baf2899dd6ac0e213f3a80528ff709064353967e9d92d25688421cb0e2e9d8b26057e8bb5a43ce7e472f907bad85de6a92c2d57000f45844af45a9a0050cfcca28057aad6e3a328}
\pessHexLine{d1796ca1634562f43c9bb416612e7f840307de34bd7464ef210145cf056cb4f21454e6cf019559e09f68d897ae6776428fb6f2fc556688496bfa337461c44df25c4ee61c70998fc7d61a65499ae00878d29c088ec70a22fa9b6cd9f3ae821c4bb02cd0301e7a3f752afed2763ad3821b24602929785a0a0f7275a97586321e61cb144a13a44da2e0490c73f2c04289450c68438c5357554676085885e3aae0b1}
\pessHexLine{882ee82a1bf347d85d58b242b970ef8bfd4a00777a713c24030ec1b2095665c303939f25fd802648a179864914dcdf732c83ea81c737f0c864d037683d205f62b61c62add50aa038f0c09282b9f0c76a34273d05f7b3b7783e6b9549ec5b5681073908ae8fb2e53fab2a33bc353e07100cbb030bc51a0e3864c32d017cbc26cbf39ee1c01a990e06a49f79427a2b811acf4eb469a876ae96a92aec81cffa029b}
\pessHexLine{a4626f27c22f9608b155807dde631c8298c2d3a979d64a4c8ccc05aa6fd8558d1998a15a1e1ec523182ddb4f680c60da1c7b7d33f9c380cf3def390ea142b7458311596e8babc2f5e3063f006809f7674142bce8b970df1ca41e582631414939107a84f876ac41e8a4e7d8c9226d1df40788162feed891bdb18cde9b88d7ce111ac28a3d2087c813087d87d8cc55ac02efd941e8ca1982b61814113651cafa2c}
\pessHexLine{b46fbeffd74eae7d72acb5e741a9b823cffbe9802925e03f23c858c20379d2317c1d968175e272b65ae85a456e225d2cfe2fb3adcebac95a2649b12d680c458102018155e7b4e7d9138e2dc5bc8cc9b2f9746003a90cd708e7cda78247f1174b7fe4eb1fe75b8b83dac108026613f1471b9e4dc40dcd6253a99c631eb10728a5c001d819b6b0da0f9e1b74498ad0cfbaa9234f71f565fb0009d6ac47c9fe9405}
\pessHexLine{f3ae22bb3a59c0030256f822af7386072b3cbd91e75b1b846c1ec2226d2731eb729af8f7d7e97e888bdf0c3c7daba8b2f0140ef6ceb28e5d1459e29cf02f0028a0d7063806641f327751245b99679e149935e602c82a5d2c7def20161eaa9265021c477400fec47cb33cc2b26c27fb5c9b05b5aa436e31f7901dd32e95e94cf202fd72e679e2872cebb4d353baf2003cf68687ba11944b1e9947281234fc6586}
\pessHexLine{ecc0f370588ee8c1c86381bb0e3d6b9d115864f4973ec87fa4eb87adf30fb93f6b0a402acfe52a3ca5cf72f55579b6bb133507911a9d23a8254fa3e62cb0cc08e0a903e58589d257dce9302e200c02295b09b0c19556c466abb5e6a985c043f8de9e3059c5ac1ccfc4480e081a0f455eb93a017c9af8efdaddf2cbcaff0c27336e386d06bd671f27449a14a08791bdabe0192cf7d0e172750fdc806d0d180aa3}
\pessHexLine{248c038123125276afc445e27fbfdb2a4475ac66ed42028f27a649012d37e9e089808ad8d2058ca4261e2fc5523bc0c85cf12f0d08c5d509aba6092632dccb6feb294738782ff1669a9562d17183dc05012cc01397e10868e69e07773be8a1320198cdc23be9acb2bf40f0aeb903d91adc2a1aeefc3325038eae337bd9f14ca2eae1f9a2836f758a04b6e113481d794c035bccda73c46847f0a396fdfb766f65}
\pessHexLine{88660bc200f4dd058f4de86cfecd4a2fe02f253588a8528a278036ae87762b5289dc4c5608803a9b0be41fc20ee62e2178b2c71a8f96807301e472f03a8daba36c7acf2345185e4c66373c55b5e54656713c6ba6d8e708e766ecfc76f708491ecc08ea094821b5d3801d5596c843601068c08c35376855b1ec36016cc216da1e18219b165c2f3e3cef31469646ad675f4676d5602a6916e03c7e4894c6c3180f}
\pessHexLine{c31c8af6b9ccc56c656e5b2b062a9179dcfab39ee4bb59facc42e6cd53d4e1e45cd315f09677d115b0f0c24351198e158f7cab5eb0934964a953ae008e04894c6c027151cf7a8a638be54d35000fc496c4b35510de0aa0b8683cb907910f9094018127090fe7a5a516a12bd0119efdc1bdbb4bacf26fb7b3e576198c6886cd6a487c034f0413409bf077051e8a074a2569d81ebe19445e0f7e14a54989c5c65c}
\pessHexLine{c62e26e9cb451ff0a4c42c63ae4695c47d3c36b22da6b230173f14f0d2cab39a05936e6bf2051c4db10c94fb5edcfa4acf7884a31f41c0ffe6501c8fa300f98091308755b17d3550200f77051863e7b9ce932db2c2478a0a3ac3c3f8e0559ff118fbc56a9a8713789e88d1e1757de2b134ec7b03d705260b1a8f07e4018441f3fc321689431dc068a207341279623c5a6db97eb39f738e682eb9889bad65e52e}
\pessHexLine{7bf7ca9679ac7488348ea62dfbee651e2f110a0486e2a189994b5bf4decf11fecdf737b9ed1e5bcc5c3dc6871cc1c69bf756f23c31407513b9fc1e1d402bdb46771e775b13b1b0ef95cb7bc1bb2ef4cb1ee340396de4f98faa0e47382403409ae10d9a739ecd6b1568a1673b37c18d4e16c48142769e391e138f083b971d75f671de1fe982c21d11cb3e97254a4f07099400b006222dab074194e090c906199c}
\pessHexLine{e0df1b9585dda853e3b1d3c6bff0910edc6814a089d6f0104e60b2ec1dbe4e1b04d6a403139cad1cba7608f86f953a9bf887ca0a42704c9bed0b9fe77025dc16074fcd7214d5997fa9b902ced3bbe1ea2aeca5e059812cc83cb507f6b49dad6380f74cc23d9ff73c9fda359740b735992d69245be882574171e0bd81b452f3a014dc1b8049890462e935fb33b25e0d0c04c49acd3c9b8be75219469ee3aaedf7}
\pessHexLine{94679f4e13d8cab61a1e0c808f143c80a4a9ec598a085b7be18aac61cb7cf04c11d95d3e990884a893bd5483f356da80f71111dd736b4a540d48ed58909ad80edc9ba1d16daf3cbc9a95bf601b4ef3143fcb0c141e49642ff36747a85562bc52aa93372b5f612fdd0bb65fcc5cc188301936eacfc5ac8a4e13eb9c81811a3ba34b3531b07c488bcfb36d7b085cd3484058cd41d120999c9e791b42f24c16cd65}
\pessHexLine{f08ef026758a962758c904d563ff390b7f37359eedc16b832f18419d430337628b34980724209420bc72a3c5b0354487457838d7cab31324d4df0276699f277acd3589dd151d4c160ac69479602e709de41187b43e30f93e14f534ede9804a2ad520c228172a1b53b590ce6787ef893ec4d6c28956d911a9f1a825f20b65a0c1da87c8838753654bfc943a0b61a5d2007a094e5c244e4106fe9c26fe60519d67}
\pessHexLine{2a07c4eaa11a9eedefb460cb56bc30c00c94286b189a2d0d9f44a41e5c36e057324476d56602eb34b143dfa43d0a67997403320cab052c9736853434f802b10262b4d2646b1cb0432b306e5613b31eb5419d875567612e91bc3939626b6d5d901f00b0b2ee2a3b362477a2d0d919db0333cd25b7860148787645253a815fb34c4e41244f9788ffb86dcd92070762a225bc65e67907405d6c5ff67f6a3bb71ebb}
\pessHexLine{8e234bbffb57107e6f30ef97478d014dbbdb1a6b2c196860d010f26a155022d5c5a2a78541fff75edf2e513c753159750e07066cc8627147ed9d19b15666c45a2a83189a6f9f2653125a5428122142164418f2a0fb4388e699c9e4fbf5e6dd692dd1dfab24d85554ab9823571815e796ac259cb85b8862cb22ca821e5a1038e560b38dde4aa59fbabce4a10fbe33462d2a9d113b74f123c75881dfc9bacee984}
\pessHexLine{d1de319e6f5ea29ed3b5d8954ac4721b432a4a5fe9458ffec3bab9bdda57a7df99f3506899feee1a6b1038d4f78d4cc88a9d262d74cfc5719c79e74ee214c1b522effae8e801bcec37ff66dd0a2cdcb68f95c3215fe06d4b61f5ce80acd8218258686a8a96343b50675d2e69b3ed5ef932b5a9a82e74029fbbca7ec5e10fbbdd1222cd02e0d864295baf96f10eb515655d6c73b4ef1a25ac84dd70bce8163b50}
\pessHexLine{faa907da3feb9c873f029e62e3c24785361355cfe8db8e7ab4f2e8728686c71a444bc41919e11523526ed30641b649a97fec552f09e2eec8eae3fbd842317afb853b247145a17ecc8b8216e8728e0e0f18f3403ba06082a7d21e557246f0bb0d21c28b4279c2bfa268dbafae751f6c69debb8d3278c39babfa3bff03ce4e686e30a6b664b97d9eb166e5846ed7799fe76e40f3f46ed7f4b20da62e2248b91e76}
\pessHexLine{58cc7a475100f49d0da330b10466d6b3eabd6f2c5683d79ad9f182185e7f7335e7c9497672183776facb329a6f8baba22906afea9099e4c3101a49b25ab86d69762251057114871acf4d519f0a4510e8f6e6c4ddafec841e1b9e0e2a4d8996eb6504f29cf64dc1f24ef56a70de8600ba3788bd30eb82886b15b7ae9744f4edcdda27a18cc31114ef851d8cf8e39dc6b267d28f9e752346a070b6b65776a528d9}
\pessHexLine{200dae3d16edec33947c79280f5f4ed65e5aaa19e3b8992dc89f6e24ba45ee91956c43d9330903ab8844baf1bcc14b48fb5b9f580ca15f12d177eff7e9cbd9dba85659f445b07635c9d5b1fbf66bb428c6b0cb662b15a5bee20f55bd1a4420550ecb9e4250e6f2501ebe1c529e1157480231aecd2c80dc9716b8c09a57f12b290a56b830769862929c792c1520ae4e45a7ea65dbea30e0fc883654e56a4662cd}
\pessHexLine{a03b24f8a60d5e9b47d61901ca72f48d280f35cc4810cbb021057737179472382b9227cf4af5b76ba988c87663e919329cc70a8f58431f07a43f15cc73ac13d9f171a92289df8421f4a03533cedb4d7f12be3cd1b9e7f013a5c7451f434105aa889f65db04c45ad0fb607dd2e4ab7d84a63e6e9ba467c1a1eded59113c6aa7c1ebbaf4225807991e4204d83399b097364d1e88086baf4ca496f2121df24cf555}
\pessHexLine{7aef6c1da39df71e1ef30d344f0ff7988a3223963c89adec93189072487655d82ce35a565bf053f45ec548581c548472fd65613c3e7de1c2d0e247253cea3bbd7da0ff2aa8668667a811a14adf95eb6832d10ad64bd19a0ddcdff515fa85f13c6cbd63ea5f295dbc678b686bd52491ef3b9dbb6c540c382e4c07cdf6c2ee1b1bbd8e964c6d022d235ffa7abe69e3e6ed492360f118d80a0d0f9100340b982c77}
\pessHexLine{133dcb6814c16ca308b5d075b52c9229c705eb14b26af3b3b367ff209aa7e684fb4ec9c463afe0a6178bd0003250629073826754be45c65753cd41cacd4d25b982c2031a0ea65d1ac8eb07422a4569621df31465a33f233a1315d99ecabd1d19f97448cf6e67262afa7655540966ccbcb230dcc5f13c3182cf5dcb76b9f55667119455011ea1f04a04309154cd05fd1a25bcd64532a2b2619a5ed94ef84f7ff6}
\pessHexLine{cc90f6d59b07070a141e412878635786c9638b5f69598b4d3a23c2cff58c50709a0c95777768c7717ea3755304712e8ce329c03bb551b2a0a6a8ae577db401434df1c1148e1b90125c1514e65ae2a8e6395431229c6e264d6fe76df1efd67fbc5f6f4ef4ed865eb380edd01e510540f824d151d72ceeb0137722c569cb0c7a632b0521d1be36f62e18d9f6f24cd8cd24f75773de9c7abbcc2ce8232634e1beb9}
\pessHexLine{2f9c1a550d5496956095695a984b9b09a86ba6fe5ff141979a809f505eeee69353027f7c73aa81bdd6e2ee6131558cb40fed17283c206f503d2eb1662763d1596ee2f80294c8c577ce3b3888f8d4837e6bc37af7fa9baffe2a7a338f53fdd7fff36abe59bf08847c7d7df5f389483ec51b7585181afa54caa5ab186142519e88fe5853c22f5aa9deaf5a735e963e7886463de752174472d82fdc5cbd3b9d1b41}
\pessHexLine{14db206649aed89db300810edb738a718fc02e20d21e30d5685168c054bf77e76c488cfd8b44f3faa374d10933158eaf870866f466646cf556400f7044e10f9aa6d04f2f8673305c5eacd29c6dc6bba8e5ebec9709ecbe6c072edc87f4e2c24daafb2d246071e144bd09b1717cabb5b8b466b376d2dcda4a78bc06b29e76ca9789e97116990d3141d560245f93993d9589f8216755c255f97028ae9c8fab466e}
\pessHexLine{dc8ab1181267b5d63bb3dc85715ddfcfb2bea05ce250e51c2a73113d616598bdf3a6ff88e3a6224216cdc60a02a184811ebe96205eeeed9205fe607a987ebf994655a25ab320e4a4fc2aaa6111dca56b1abc590beee906cd17178ce81b0dddd173b7714124bf9aabff79ef77ebd4dbc5d96e8417add7ae476bdc239e06aa4bdca3f1858a18901271ec6daa40330b2eb4d9b0a3f397bc9a6faffefef6f65e22b2}
\pessHexLine{c6d08b4a077d7596c1463387186ac57e7914c51a901b61dae4688e3343f9d0e24f9e4512c6256fe7f112162099b4ab34bd872d72a6ec3faaa1814b7549cf2d588b579f07b72ba468c4d9a252834b8c319b0b82b92fed8447b9d664324900d22c7d9d4c1b2ffaa0a444145807532775350e4b9bd66cc45c4df919d5a97069200fcb452c0ce4f67478c88ea802b57d69f80c616c304a53e64999110395addef616}
\pessHexLine{3fd95aca2808e455e7c5f13c4881c1875699caca9681541a7c23c751dc8d38cc3be3eaa5e84d24259cc2bcaa70c4b2592bbaf579f1777afd60477525bea39f4cdf631983b4fbc8cab603bc8beccae2fe64b78d29a7524f13fe4dadb9d091559a6795897ffecb77bfc9a6fdf1cd78e04f25caba7c0a9c6d8832337f11d06ccccddb82b7908f643e1715eb6ec230c277fa5c4ac57936ced2ce8ee8e66afe6d3d12}
\pessHexLine{50885a3e5ef8a25a410dec0607ce2910e82eac09a0b4b8f508ef889cac1a85c61b82805579a87fba31ec19d13c94e46802f5cedb545cd79742485c54df08cdb520fe78f4a507c10ed138218c95a7a3795f34aa6f258396e285e13cce3bc7559730aef26ebf936e982326a3dab8e214c465ca27ebc1fa8a7a7308e2cfa2eaea84d29595473837a03fb49b9333673d220ecc9159c00cd7088af6389b179b5418c1}
\pessHexLine{d40a00d772a96bf8501bc6758e961ec1f6cfdc897c368a5f5fce898044dfe2cd435b5a09f63026ee9e86c9bc0b83881bd977eca4a772900882d06bd0775376d2023b13e57c0ce689f154dc3b279e1c4938d5e5d01c9f82ca80dfacf274347a2bc60a2a3a9106b4a118d1c37f065ddbcbe279bc64b42007335e76322fb1d6560c4cb8999a550b96b77d589c0691bbd32755052987b8bca0862b621897c5f3dded}
\pessHexLine{fa581c440eb948e258ac8d7eccf5783d47a5a97146a80a3939ff669c3892a2d3d69b62f2463b5e1ff2c250f0607d906e46b50a262013abafe31d86ed19959d86067708ca7d5e754cd83057d1de9632177e76ac2e6064733e3ba0c730b487c3897095a6af335d5b2e3b013cad9fe8b5c7aa480380796624ff4c11f6623ec6ef6356afd4747e288fb4359f2812888c2404c3bc5e56e59ec0c70acdae5601545ab9}
\pessHexLine{f52eab09c2678b5ed180ba71410e5688c4fcff08ee29e539379d884cd53a0b887209f20ce1f8991ca27389bee24c9fe4284ae65d183b6525a56e30b3d2d71c5f20cc27beec183bd9598c5bca395eb949b4218bd1d4369c7250b20ee06c9ac5037b880e0e2429ee7c66a64ff3dca80e659b8732405ac0da5291b6fabef1f930b126a56d251fa39d978c35a21e5d690a978710aba86cf102b8bd09caedb30bec6f}
\pessHexLine{9fed71c2cc5eb92f0ab27b8ba573b7ad56eaab431c3e988c7c53a295a5a24ec7b498c781912ea3a3b5e3dc90fee5edd59bc7d144f4e7775ae2a6890ba69e980a4c48aa33091411e44b8b1d0996ab651a3f1a4648c816cd75766dfb2045f4b1d42f3d9ed68daaf593261d8a518b1b4f5b25f2a1184617f3da88fdb8813ca8c787762a99d69d86bd3490e314ec637a9a3620f050b59d3ddae84ad16b1c6e12a123}
\pessHexLine{d7ec95020436c24e1e1bba1db122e97b6dacfe42b9389a07b8de149f8a9d91c131fc96d3d42eae2c9782f744a9b30f0e7d100752011197de36859192c701655e1cce13c967c194936a6d3eba49cb61c6be9ce022ce71981b98c9a4b9f65c755abf5437a6cd770f48e79d1bd25fd6787f73c301e9615c74c2c456d25f1ed66a5aa9ca35bb44243f7d741dfce1bd7316b16ead1fed3497b5eb2a7d818ea1f94fcb}
\pessHexLine{647c369e77c718f2e36332210b51e52c82b551cf9fa987c262e5167c89785065b7c16d461b5ef525a1c4324b451572f9152f0feafe3a42ce2b2dee924df6e2c50d351157d0fb053e3a9152d1417c16ad88629b4104961350f295a93e5c1ecfe30c446ba2ca675d6539e543bb630dd9900ac4835c424ab53a9bb4bdaa702d3e498eaefca01430a350dce531dd036df6f0b6cdde9015d15819cc272daef04229a2}
\pessHexLine{003d061f6d77415fcb32a62952d484f9575a36d5b377fe773f5f9f1c882fbf852db8168aa21dfa3acde4d5c5d14d1e91feceac37b24d12842c8e2685a16f2866a838b32ac6d9abf9be52fdc756e6cdb953621c317034561dbfec56d92eca37650d26589a12d4701c2dd24d91448f98724bf533a20eff289cefbfffd7073c4cbb55c42f449ac73d222776edae6a20f823ccdc4d3fba4239fe60c0a8c56eb6892d}
\pessHexLine{9950926ad7792be58842586c8ddb37a757234a704d0ba00b51cf520a83bb02d1c85e68ff5abaaf3b4ea87879735a6fe9db634bd5de709869e7c6727f3f63096d00a973da214a615b9bd57495c712b7f67a167bcf9c3999504de3641316888d281790619c1bc5035e9107d2844cb16c8f9177e7383d453108bf0f6b75a6c9b99f66b81ba973a1406d790e7eace2dd6787f176b4ebaf1e4cb835263a8ff6b7dc96}
\pessHexLine{0733c425347c88ad89d0b89c42a72bccf844d39199b6aa3e89a12d7c20cbb9b1fcf9efeb665f9f98823aa78cb1725e38b9e1c933b9f06d2bab166e3f85347bf4fdae53d62971e03d24aad1820da1f4717120dcfaced3afd4386757ad53ea526e6dc8d36aa30a5818063f551acd08988a18253347fbfaaa0cfe06e635c353be9acf0ce8611ca52fe35aa09f550419255d1a5c45482d4a3c236ba1306ab6ace3c5}
\pessHexLine{884e79b1689500ee33c56bfcf9713cc43001f117dcc150eb18731bccd67ad9993170d08b96a9c1995b8b5650782d47fd4114400521b7b3d7ed77effb2ddea7f7d6ad9622b664350a0c886e86e930865292d36b987de12c09b85a98aee77467629da6484a0b311b736e2c7f7d331e98d9885d1b85e154db6837c6eca3381fb0cdc190bd09978814d7632671cd29f8e98df15bfb1a459176766afb37daa17f6c57}
\pessHexLine{1fdf89d800439201d70d46987094c0b2e09028c1837a4d25578c3e8bf230c955ab95b97511deb6cf3baff810c977b7ed6f274b2577848444f8adc7eea626e8b4209a12e9c21f567be5e85f14e626c955e115bd9576b47a088dbf249443cf566860dc356c7c35c6fb9fde5fd396ffe156efc380f111e38954a933a9394e870586c771403b8edc92948af47fe8b5449fa3b8bfbe607156908eb330ad7dca6afdb2}
\pessHexLine{21dedc13855445525176c2490e35d3e1b0a0ef4234d30b60366dae116b6b557406bb9d2c34a1aaa60d3170fdf5e98bc6767746f0edfb773fceb7fff7c4c81d7692d782b0f862fd9ee27abb4c54fe5a1b4340580b9e8179a5ef5eb7dbab44ba156bd2077f11f2fb6c8c1fc65e4e16a01571181c736faba7f6e89278d79c0c1c0e84cd6cd83e9b9aa200bd58bc51aecce0fa611b236e5f32bae3aee7fee2333534}
\pessHexLine{238ea320d07fa5816315d1405be086b3b12e99ddb516ac8a060992df221a6179bff217dd1f773eeb0f304aa84a6299515a2ee8a83d6928429142a4f3c4cb16c4d09825f82f56cd2c7a9d83d628acfa8cffa201de7b75a9ba833b0c33c5e06934d28b110d8aad2ad363fd39b2f673f2e2f555212eaf2218a3deb3b3fafeed8b47f60449439c8f5ea8d08527a780acf20855d12fed0edf4ac620de672d4b1bb2aa}
\pessHexLine{d18eca2cfa735bb046c8f0cbbfbd1324eef3d2f7129440df16c97b7d323114cab8685c2e4299fa47d4f9f3288774262d43a299dad9263e77dbfeefafbf7ffdc871d7acbaaa9d8c60a5c31f2c9b340762e222cc496916cbd3ee4ac027054b1d37f7584d31e82744a6ce78f61330265b317ae76d34e2435958aab731557ee04b4ed0b60ae5d02d30842fc7e0245b5fe89857ee556fccbe208a6fdaed8feba7764f}
\pessHexLine{534b0b13db6e3ced191532b8dcc514b44627aef7dc6ca237a714afba89507c5e6d234506360ec99cf77884bbffb284754f4eed82a0a4be7867d4d679ee905544b0a76c0232c2342609e3eb6dd100cae1bdf295dff1b0d39ddc849f19c921caf9b5f0dcdb937cad328291c7423a5cf8361c1d0b11a7200564965162ccc3a3bf374a7648ff3993b143995ab5f9d9d48c581e5a330b4836a1c7681c8d597ece34ac}
\pessHexLine{1830538853f8555439362d4a46aa847c27bd40d3a9d28dca80e8cb9ffc4102fac14c81f7bce814636ef5506747f410fb89b57a0d5a9c62f34204988609456a178dae6d3c82fe05924ce6e571fcf1cdfdf5a047e909ae56e4d0a36aa40bc7fd3e837b4291c7354914218c7efa34144ab489e343ac6e5b7a76afd3e308fec11b49ae63dc998418a2e16aada4191c9d0e0d5353ed135c9619471657a72919f95415}
\pessHexLine{0553ac4dd6f6f3e3791088ab4d548bca8c95464140775b3d03a1d62dd2b7b3433254f130825055ce45535ba6ab1c37b9767e204fdcf18fc3627d540efef6444d1ebdb1bcf90c43fbb51c2d612de65a467302fecb2bc554c5873b887d792c0f5e06fec706d13f6f87a11f0f956981e78a03f1d26f3d4af4c20848721aadd2e483a3136d06e600dd19ebf4f14b40e34f1849191aad62ad54e30e9fd28ddf574191}
\pessHexLine{032547669202ca84c58512735699d3971252ad2f88e1b16aa74f862a2146eecc14c7b522e553ef40251f2303faee42e7642f147ccf19eb8e3521b1aa7de5f77ac1c3efa0d989c199456c509b60aa1674665930804d7a6cd193b5183d13cfe2c5c2bb4320a3f6d2d06d8d4ca3baf6e227ff3a73f470786254e563b3579fca002225610b8e89ef791fc444da348e29c38948ad1e2b9423f22f2acad4bd36c6b3ef}
\pessHexLine{2c4fe2783a4108e67165502baebec2f1ed50889b43752c7247ae0f44269815232d257095585551f19469b47c9f0db34ee2f8d36a88793c7c21ca4ada63c97733b770bd924faa584e289e1854464ce9ad73baa5a00c13a08cc9a98ce83f0afe4599f3d7401ea64a343b0cdab1261863d17316eeec02e70b7369e19735b00a9b4cd56cc11ead9b81d59a8d82f2fe8c95f1bfde22e5fb702e2e02248510f4bb5661}
\pessHexLine{0815f13dcd1e9edb582623f452b47591b43e6edbece682db6c64bdc258fde5611c60e241143bb42e66c718bf8ae30874dc8b2307ad55a40803cd49652fdc3467c2eb4d0ba6b7c3d946f9ac8433a2782ced9b8dd75e0d2408d2722daa0f5aaa11301936025e9d23a06285bbddd6e280dfe7b113bd50f38c37f1f1a6ef64aca818bc9555d6b9b6f2435b0012be554ad15517aff4092537e45a43b51c5be681c2a9}
\pessHexLine{d68b0bf99c201eb57347378bd8b54f0d33e4b028a5530fe87b6937302553a2131ba674898a28958f34e8795220d5b97362b80f6bfcd6bb46d1a2378e22d3705e70db582897206dc27b43102736a15de5ed15421c993aaedab6e7286747f0a87d51455b25d1a3fa40118d9c87d100a7c7a7a8629eb00b36712ab0ed8502b5100473b0b111ec2aebfc401e96f0b6e2564a3468891d5e94a0956e383a2cb9d155df}
\pessHexLine{55c6b547aca5410c6c130ad38a647d7746fefebe5d5d3f4c9a34be318db8a2f126ee56986fab49eccc55619820068adcfe5a423b47b35ea2ad3e7bb1c596fda79b4dfe7a7b75fdfa7fbc7d7bfd5b9fcb238b300e0bd2021ae189517354d286ef54add5ad08706f4785c8363d50db786c8647846b42395ed7671fff51cbf4a92bc252050becca08a772ad1d33fa58c188026ebc0351b59b11ad8a10116e48f6b0}
\pessHexLine{8cb0cd70eebf3efff4a3d5e83f4f9c63f540fd155ae8a2f14afc43983a8ec38eaa2d1c7e8dd36f8aa6e4e0c818d5712f728ea7fdfc8cefcef1c0afafde7c7b729fa3bae6f48b047a75bbf5ddf9b69a687c5b4b7485691c4bd388f03147851c3fa07ae0b80015acf9f460f2c9f37e4528f7d5c473d9336b7f57665644575a1d5d8925053d4631e5aa2ac4ace9d66f2be496950c918cb348298b61b6339efdfaab}
\pessHexLine{9f7f5e27fd15156260b5b7bb3069d2062f39e0ee8ccd40c77ea3dba858c4a1b82caefaaab6aa7eef954bde2256e784f06dbb3a11fe51ae750289de0cee3419be305ef8b356d841f30c1cad545b9d1c6a68a9efb0b911561a5afa6ff7fc001e9d2ba009dd5b9cc8abad8a32e246195b4f31fae5f5398af299106937be642aaeca0e6202338531fc78f6eb3fdc549f5048ecaa7b19edc78246786769abb6e3caac}
\pessHexLine{3c3266c2e7422f3ae51ab777c90cf145473f7474a97c4649ec78be78c98769fca786bd1063dfc6f2848478ed100bcba116a1a2a5ea5e5566c4c72ae7cf40f8387a2b216847e4ce00fbb31efff5d57fae795f0a20383a3027025de019ef044a2bcdbd4ea11cb8af0fc1f2c6c5185e603b169b6924ddc5c654fa0b9ffb612ae8e4c8f164100f878ce4b8e2c72a2bbb20680cd0e29a792aed08828735e948309b39}
\pessHexLine{8f6ce9d6df7376173f7db7f2a9500e53ba27e22938084fd37ddcc866ea370e7a2fdcf688bb09b58bad0781c6a16d983cdbb120296dc5aef5c95cdf2f8de7984f7a7d6ff405dbb9b02b83cbbb57c6a767c070a80891d522341efb0a6d9bc56d98f012bdf0aa007460669445cf0be19e947e80a24ee6fe67a6e39fac17a2d2123ec8139dee92220a837a5703ab4e1cb54254f5eb02a8f5f35f45e8ef6abe5f873b}
\pessHexLine{dfe9b9efe0662f5ba5e42e6881893c86e9a6187d7c27985e3174601cb7431bf5279591fc468518946ee6eff5dcffe2e1bfe7f2f5eaceb8f5879f6fdefe7dbdc1ca55cff87f77a1fdf476f24fbfbffad050daae5f9dfcccab7df3f6a757edd51d48fda79fdaedf871cd57a3e97f5eedb7d7d7f410bfeabfbcdaefaff583d76fdfbdbf59af6ed6cfd7ed970fbffdbe59ef7ebcfee587bbbf764d3d2efffaaf6ed6}
\pessHexLine{fb776b2ab0f5f7abb7efdffd707bd3debc3bc0d00f774ffce178a27e42bcf9b79fe9efafae6f7ff88925bc7e78d37e5aeff407fecff16ff5efbf7ad3ae7fa1b829e95dddaeaf106f6c6ffea058afdee937faeaf676fdf4f3edafc17dfecfff26a0f5fc9fb8bbff7bf7821f78f7fc78fef4f6edcfcffec307d97bfe9fbe59936b91f5fbe307fe9d45f4bbfffadd7f03504b030414000000080000002100c10565}
\pessHexLine{417e100000d232000018000000486973746f726963616c2f42697274686461792e6c65616eed5bdd6ee4c875beefa7a85c0da9a15a2339be99b58268b013d88ab2bbc818bbb398f41014592d526293bdfc69756b61c08883c5ace38bc44e622048e02048906c1e20cec55ed99701f61da227c9774efd92ddd268e2f82a5960d464b1ead4f9ab73be73c85dd4595fcac964d99f97452a8ac5b26e3af1d1f3172f}
\pessHexLine{a6efcbaa9527e545dd145dbe78912c9665515d4cf494a42cc51f255d5e16e7d367495ba4d33f9649a92e2793df7f25d7cbba9533a109b732ed8aba9a4c0ef67f479c54a26eb2a24a9acdfe422eea6623ce8ba6cbb30417755f65625e372211f3622d33d1c8b6c87a8929d5549c882e594a91d6555bb45d3ba9e7a2a832b994f85375a2af0a2c5d8824cbb0ac1559935cb7e21a0280ccb24c52b9c0b4a9f8fe75}
\pessHexLine{3d584744db4927db4e64457b591718cb9372255b811dba5c8a0c5c5c5449078640ae0271f54cae24d8bfa8eb4c5cc9cd54ec1f4caa6421db25f6527afc08b49b675abec9a4955d5c2f491902faec6433edabbe95d90ba5a18f93a615f3a46c61941aec8936c54f269e15171f824ed2d54dab1eb07d9e15fa62db5093aaaed27ab1ecbbe4bc94ce02aba42978e4f313f1b1f8443c15dfdf2ce5de0fc4ab3f003f}
\pessHexLine{b8142733f1ea7d9916194d7bfe19df7f505772b1ec36b82123ee8b8f9afa3c392fca0263d00359ab2a3a490a614364b261c5199340af5d539cf7c404ab299373316fe467e2f36fbedac1c4375fcd44d0e20106a033dc87b8b9fdb3bf174f8f453b4d9326130722d0d3d53d13c2947032c1d6752317bc430c4d54f2e29d367a226ebffc27c55f4b3b9e6f2602b2cceb32e3d1f704fcbbe88a15e41fed56ca18ca}
\pessHexLine{1ad03c21929a18d13db42493e5b2dc88202b5676ddf946c8759276f1a2cee234814ffa42c6d817c482274f4950f19dc1436c144e8f40764440e98b76803956237e315457318e0cb1dc0d990629a118c7b3db37ff26ba503cf606bea28163239a7ed259e9f26425454eecdae58a4f65262cb054d4b835ed63d1e9999a94d8a11470a904b322c47ccbe70afc7458d7226025e215311689db2ffe8262430c75cf44}
\pessHexLine{dfe2985028b9684e9a0b11ccfb4aacb58f1dff1e2e0fc6ba15f94875cb06e7fef3673bbcead96cec0081a7da6763d5fefae7fff98f0355ee8d55497288ba82b368597cf9898f3eeda291a76034121f2434a985e6fa7206420d078781188b04b172ecafcc5ff051532ce47793369fea837c965ce3f1542df9d52f61bd37a2f51837fca625661469520e79c7725e1b09ba42904650481155d53db286243176edaa}
\pessHexLine{aca7a5862c71db2f2266528fe13e3eafeb525addcc8b128e1023c7c49092bdc23ea38360868875a71a0a4cad44840daed81bfe3adc3ecbfa9ac28fb802633fe5e163d0b01169599849e458b15a84c970adf6bffefdefc2107f9c1d88c7fb370dd69684d98fa55f2b13d0da2b0a2f5ffc15067e248a084f0af56ce844af68ae7315dad9f03a730cd12475ae862ced0a107a7317228e3d7e30a26f9c33cb7527d6}
\pessHexLine{43c7300ab006a201de3fb2ca9999c886bf94fee3ba1931acced3dd76d3e74d33478c1e8a7d11d01fe5bfe1ebab51f4ca38da9a88358eb76af2db02b625d6baec65a3b17996d2b36df7d9ed3d63123a35b164240979f33587231b24080c945e3c68fb736c3a8e197adb98205667cf973f413f125bb467438bda8d96f5f578db76a619c41d45e34850066c65391701a6c7958c6f645343e03c9b56f251a84e3f4d}
\pessHexLine{626adbcbd43c0d4e3e4cd37e995469a1401a618fa282db00a2898ba6ee9718060845b66538c9fa0748d0299df025a3a42a950c55062eb64c8ae6be2311e42d0dbc6f70644b076210edddd1f8ca1e8dd0e10dcf3df786234468e09bbd736977f4ee4ac66fc9212a87d6f3d82160b2b2b51bf2666493a7e5a020f25b30c20ae038d7f6262bbad012b9537bd765decf44025e0ae3303b6639766e2c74e3733d5285}
\pessHexLine{561f01ef84c0b2528307d8940e1db9764175ced33b88d1367ee880b9dcad672b212ab723652e8d47031f9c92b2fc7b9f0db83c11a383015ed5cfbcbbfdd31f92c09ac92bad1fa28f194a69b898f8bb2bdbe7c80df4088765d9142b143582725e5e747f2837ed3d30795015d0c0e7a7ea18fc4081855487a953ce501e9e0ec0bf02d6c77efed5095a65c88262db35272c14a2a13ac827a8851645c92586fcac4f}
\pessHexLine{cafda5ab3b224167f1ba687178e54542271733d3ba6964c9959a2a49265c92b4d0652b5442f368909a4a4931fb9baf0f82c3c7df7c8d50739dcb06127f2d8a966a189cf7aeee92521070190404e5f3657d0d21de416dae9ac21dabce2af23e25ae4c120af205fbf9774470aac7f656a1b201815a1477187df34302012a3c9046111acc248e617a8ab88c08277cf90fe29277b40b383ea5e25239faeaf5910585}
\pessHexLine{a7d88d9445bfea14ec8489605ae344b2ef35d957231367e69d78b184c44b7a7207593de525c71e431aeedbface052d69874ec575a8973c1f2c1973630fdc422615f4b3d480143b1d0b08eb9d689d6f5ff20d9d3b3533262e66e360ab1919401be5fa63b4838cd635bd8c932af3a8bc5a460ea823eeb189bd28259191339f5fa7f097f8792d8e94994884c7ca7caf8f1e284cdce2d835f27f53261839e50b0160}
\pessHexLine{437cddbef94bb89b76fb886f2fdd6d1014738a0e18c3b9abc44ac81247fe09958fca2bad20f49faaa8bd9a0021133ff6390e26804521e2775c71e9ad48f3a4ba900f777beb61f8fd177ba74f96234bea8d4d96f494c865cacc4ea319d61ddcf0f986c027104f5e90f68ae34bfb08751a1013829c1b1a1853efc5fb309c324e46b0eb678d447129bfd7c999b7da4b69ad4d5aabd9604b557a831d536c73dc41c4}
\pessHexLine{2116ad071c13bce5bcac9cdd3384821bdc389abda7ca33e3f4543ab2cbbb1a12cefe1cd4bc53bbe5e2c3a25379233500c4a102687d45a5c9f564a84fecf35c0f6ab120d5ccdc2b7e2a1772c9be5fb2b5b17f5577b1aa56a658964f3cddbfca23f132e2c015097b9ef26a362c097c11711ae19d24a84ef7ac8748452c95f353bb1ae98fd6e7e9b46b920afe48d800be4d3fc079ca6671535ce49d0d22c1927dd7}
\pessHexLine{18f479186e35a98af99ca047e00329958d0e1f07a74f7536527d287350cc303bbcda022add63df57d40984cd638f43c55790705564c9c257f2c52e4c036135f87fce1562dba729b5809749932c24a10c6a2a13ced31ddd6ed4033e4fba3497aded4df2fd770bb070261261f1beed41dac29158e41c7c7086ead1e01676756c65fa9fdc620657f37901be0028c8e2ae32b9a3bf4c4843b41040ac92b24735f23e}
\pessHexLine{b40f70027e79a055a6b690dd238333c4558e4cd21cfe96c9e9e4035fe2548a73d95d133ea74d6a5d326d84864ba4ae6cbc1b00114cd72f6436c041d0654c02c6b68fef019a2b91d8628970ab5096dd81724e343cc94b7798d492c2f60713823f8df75c51f3276822597917c4b1b59921ae2f2e43bbb679fb5ab3b1b972abb7d0193cddb9d3b8a948cec5295aa12b8229809eecf5efb09cd762dd0139e5635cdd}
\pessHexLine{87cc8261e3ead73f1f76b24295c074ac1aa137b11640ded7d343dd79522a54896d7a24363c68757317bc4b0d1063d86f1a48c61cdc0e358386965ea90adafbd4610260298262abe963f62038ac6be3615d8944a3a2b3ae3f4bc097c86e686373b393b8e1f5c1d49bddd4f3c301790ddf3b83da44a688a494150d1a50ed5eb00b9a5423e2503a7a47a0478023a058adfd79407f88f6036c35c4888a0c1516de64}
\pessHexLine{f034d6abdfd5b0a78a0d6aa1c196b6066bec611ae03a979607c0258db670d2604437c60d2ce992beab2dcacd65243ccd699d29d9d50a959a5c5242f68987657a4c3d0eaf689f0cb08f62b274f6d038c83592ae14490a568c8b7612681e42a0710474bef6abd3548985e449be951f850a13d8c99cf4177555ab3638015ec0985ffc2bb50a8adb5f50c9559f7709820406f3f25194378f30ec15f49eba19e91483}
\pessHexLine{25eb285febf981ed7533ef21cf2e1f0da66fa27c73dff4e6916d053393eb082bd66a916b09db9ca69510dcb80ada758a6ef8f611ee6f54e728f4da7bbae2bd52f8e386c3eb637bab0ecbe17e70b87fb3dd397ee29a51fb37a3d69377d0cd2426b207f237ecfa5ea308947cb4157aa7fae96099f76e713740bf7111e15b662df8a6c6d5e3ab3d9f822dd262c79c996964dd8927e9cc9bcc01b8c5185e4fa43ed6}
\pessHexLine{0836ee1f191b5c85baf56b65be0a27a642083c29f5e681ee74b1ffc32ddacd62e1317ce8d51489293f7634d0e83070cab813e4ba17bd0ee65a075030770b8d7e4b63d1efcdc5d5af7e99dcbef95b009d2fff599ca91256e3cf7d8efba840cab268c78d29825aa6377578f0ed01de32302b7658d1035cf9a966f434fc3f88becefbec4292806368f0fa48374182abbd04777a7e86c227a3bc76c23b7ca8becdf8}
\pessHexLine{845427c9e29ff0f0c77a367fe961985b47230c8489f404f8680083f4831fa16efb34d267436fbba67765f5824a3a42507a7463463fe5d197ac01754d4c513b8a7e3fb5f1e990fdf1e0dbbf2dcc77c9ac1bf602427f8c48b6590f08045e8603016ce6bf4f903b80e299abb886f6d4cf6fdc735b88214a9fe9c72bf718f14d0ff60f8690f9993e4a6743e07506e0f5d0777e5ea61912b9990dbe22b1f30f5d2ada}
\pessHexLine{0260390bcafe86c4f724ca4f91f1b6de066a7c53aa8e40ee3e9f187c69929f217a7188bb5baadccb362b2bc86a28c86ab720f4766aa532a6ee13b3e2c759f986df62406aa7f57e69b7e225ccb5490cab51540e3596c1324be0b4e1eca6be91e153bffb456d7e6a97d8b871687aa53bf02fa5ac3317484c1e48c23132dfa14ab50113337a8b6e66d65ad4f3a39446a2e208d469e45e776e3d9bf9268539e98149}
\pessHexLine{59c8f6500e6564fa5408463656f653a16f576af05283c46aece077b580fd0e15f48fac45ded20ca2261081b57ed44e5b1db263b0830f9b6847f6c1d11e1b1ebb99e6d510d2f8e808de12d00b61758f2d1bda239c853aee30edf6b37b118bc21e6370b02296809a77c0000eb4aa2d65f619a380960a3c65f551b3304fcab9a7ee23e7e95b8d6cb0a414101b45ba6763cbdf658423bbce839f776a864fcf2e75b0}
\pessHexLine{09904de2aa5f78a855cb106ab18e4257e8790bc64abc5b69fe7bcfd67652d441b30eb905a4093ad1a3ed561421200ff900de00c1103e219c917b915a85a3a7e36ceaed1d6afcef8f38a3bdd528d6141ef36611edad5d9d4479787d36287dfc1aea65f46994bf8c72fcad64944b5d4f318229c89dd6f467e31752446bc732d3d33c0761fe98f6d4751ccde71473f86f5aaf642341bd5af69d6b764ec587c836fa}
\pessHexLine{9bdcc992aa517f22215dd7b79c8a174be0df8e8214b72e79037a075373cbd66c3c592268f1be6d7123c5ed4f7edc1f1cddfee4cf85acda1e1bc1e88d5c4a6e859acf81b151451fece29906ce0354adb982e7548346666fbabf436cad0121b3b7134ed3cbd81bef556caffc490ba492b6796b2ba94fddc9b7e35eb3da5cbd1bee0da0a4f07f8c7d69c317fc81f61602d66c6d4360ffc19a25dad0b53efd0614ff}
\pessHexLine{3f1c7e001c5641aaa54e9ef637ff830afd491cbde7a3cfb70810f2676082bf823b16ce71f8ad1039020727a64a5fa591af16ef09b079c1555c9ad7752b55e8a4a059a61a3b94366236bf2133e24f84ad01075c4ddc9b4eff1ba5965e4850e65684b9562d426ad2a6333fa5dd238e4e0288fc8d91a77158bda1afd30622b91aeec75f58b675ef9a63289c22f05a60cc22c11eaa930b4c80271dda30bea3704744}
\pessHexLine{b9127c2e87592a250e27d6fbf45b53dece460b3d085f4566d0dae01f1b151ebc9425e7d57c6508e8a8a2bd19ce39716fd0d724fe46a510259e1721e83133442ac02cb303a68796466e93cf7d2adc28049b8bdbbff90fa23699c82aa37fbbfe078bff06504b030414000000080000002100f16aaa46af0c0000f924000021000000486973746f726963616c2f4269727468646179416c676f726974686d2e6c65}
\pessHexLine{616ebd5a4b8fdcc611bef357744ee2ac29ae766c5f369ec012e4600d49b60029d04190680ed9b36c2f5f263933bbe304709cc0506e49e024a7c00112200e90bb724eeefa11fb4bf2557537d99c19add751123d7686dd5dd5d5d5f5f8aab845952e73e979f5729eab44a8a2ae9a4e9ca8b6ab1a95c4797847355d96c6177796e9a9ec3ceffda7f2bcae5af94c189256269daa4acf3bbcf903715b2cd4b94c45d7}
\pessHexLine{a838178baa11b14865d94a71a0ca4e9ecae640a8b2ede23291a1781417752e45554a31cfabe44c10eb52969db72c15888bfc42cc25be48d1d252559e0ad5b52255bc65dc5c04a28ed394368c1b881788b8c4f7752530dac8b6f55af9d95262b336148f33293a251bec82e3b5d816ec218c4a318eb97699605d2beaa6aa16a1b879e8957121db3a4ea478f8c1a347e1c3b8968dd587e755b52c459be0231577d4}
\pessHexLine{e9c7988ca1b5564fdca553df51a578d8a8429ec46de67965552655512fbb788e633b8abb293e84769a056da595d6e2ac5843cbe91c32bd694ee41c9e656cbb6699744ba888777c98c7a5f09f8863f1f8a29613b1ce64233d211ef3967a941f495dc3f36dc3bc1f6011e9f9c7b8370c69063c4194e3191ac1949170446618f7841fe17e8bbabbc092feeb36837d6bb6f9dc9509a6f153a524d8079fed70d95de1}
\pessHexLine{f2c0c8fd788d05efd387d68e3e33a665dce4b4bb1ebefceab7e2e39a744e8afdd71fc49309d6e4f15ce6a335b842feec05496552a572b4c6e89dbe5a953bec9f788ec9f5d7e9ad62781371f8dcdeebcf3ceb44c2bfc3a7b457ff64e228ff4e68ae7d86afe674d726d406a229f9caaf4bdadb12d1f6367135757fcffb76b693d766b14f82eb3171cd659f2898ff3e0cf609422cbc783e6fe4cac4d98b3d9cfc33}
\pessHexLine{8c5cfef277e0398329f9f62a617e56ae093df83e142fced88afafdf4ccbe8989e7a572a1c33319fe951b0bbd22b4529e196128983da80ac4e9365cab2efb890ed6f7d923fc2b678d1982b191a45996e2a9abb427cfae14ca3f93e4994facc7912b423d19c6c6826ebb6caf47eddc5978141e4dc2aaf9204772f217102312b31f217d95e913d59550d6c3583582b6f3b523a78f11ff5b62611c9b79f0cfe9041f}
\pessHexLine{53abdd559cabf4cd4eb5f7440f9baad6c7b87cf10bb109304fea3b63213331132dd42e3698fdabd840b2cb5ffd099f537ea625343633dfa68ea81f5eeb0ad2aa886151ece92dbce23fbc96ef7d88172f84d95a0f4d7787bef3a848ef001105595b54c8622e9bf67f756436af0f89e8f2c51762ad4fa86d6eed9c0e34df793ac3515b9bc3b2033e3827b6c60ef588e17dcebccf77d9ecdc85bf61f1b577f8d519}
\pessHexLine{cfefbb0b5c1bb3f8eeeb409c9b5f606d12130ac824b3741c4e5040c0fc4f35e70b781c73cee215dc89e4b9986d341720a0a28ec553081464409b4b4244a23ae3f5f23c4e3a22b8fcfd3f84d57884bf9964ee2541ca1dde6fe4dbc3ddd943d29fab84ace61dabe99b6fb3f320bb08a2cb6ffe46c45b62446db50468256120ff668b340ea2204b0de57d5c5e08fb8d162a075c7c10d761518bec7c8b664e34f3ab}
\pessHexLine{692e1c3d82a4b73152624c82a4c1686c4e63c4d3f324a41dc009a3d7bbd8a451f32547dc6ac1701a9c97a801baf8f4b42f0880464b9e4405d12aca671af7b76a0384c03795aac5029015588a3345d0237b82c5269d12d06819fd520c2ba8e278ccfc3f3fb100493cb580e404aefd18c3271a80312a7e4a8ea4821eb460819a3cd37e529bc47702a7688dcf6129e7425ad627c6577fa6711aea51f65aaad3acd3}
\pessHexLine{365287f609867440bc369471fac169bf3e82b996f2549315cbdc3efb96851d8820d298cf3033706b978563a3cdba57458899a855a745ac8f8af22e31768cdc8783fe860ed4cbad46960e5c5dd7f0631d0a99555295a78d681679bf04fb341508a37e24c9e2f2140a26e61723e6ac12d52be4823c6c98ee1990fc975ffddaee4beac1dec188588fd014fcfe9973a4c8bd085a35a482c16aa222864dfd7f4cc707}
\pessHexLine{e8ebc731c48c2925da18eb3bd6fc58d4a29d842c1e23940d211470208bdae8985487a8995148ea058a1668cd682a2c668bb57139c72895f59e0e5dba067e0a01793d8b1ac2c5e0ad492753fdac37081c8df5a71f2c2ad8ba20d2c89506e39aca35169ef3c206e1d5db570f6d67731d966ee73955f3f378ae7285ca604e9196f252439535207ca3a3518ba20bb150261cc04ca7605d79d9455d619e72d927495c}
\pessHexLine{5f7ef9f34fb8c1a01fbec443635a079f2df135a5dabd686d00a436c4222eb075dc7873d3361073eea30884e20221eca38a5b120116aeaa860f657b201cf150dcd308f72554eb0197a8b25e82bcd25bd06d7020b4666dba2c11375da27ed7fd506607749622bbfcf20bf1ea6b61618e36ca3b9a102002d36f1d4d98648c953262ae770993b84901c9fe22a6cf4b9a02bf63714bbc07c63da659a84451030273b4}
\pessHexLine{d2a5bc69c50d5511237840ce09cf18e213918894e5fb23714f0cf3841e527e608e66b5db95308ee75bf3e5ed703af8cbd00121b607be3f7dae42c063a38763de8cf89e1c38b29a3d86a6c8153bf43d979e55b27f1bc334a956b2a1f31bae84f9ce47000c97a059dba28abdd8c43f0e086b0a08fffcbbaf9759184a689921d2e58b6f1986c37df58a1e511a0adde5586b5b3947241970a61193fed059fc2396fd}
\pessHexLine{f0e8d62d17093f6270634fc070782c8b0b890dc3ff12ecdf0f9fd500a0b78e7c2d108de276b865fa58398b067b0d0c54df3fb762c1d7ce91f75ca3bec0738ee8ce5d9c837ab635b2d6e6941ef6e674bc634c1cbe203aeee7007637b6e2e7d3031ffffc9249e0e018d1b77ac623340fd6e4fd03e783de9b75387c13e6afbe365ffb3c7874e84fdf2566476fa593c9044733bb330ba2b7aa7332a6930459416eb5}
\pessHexLine{b3b47d88b56e8dd858e6d8f13679df26399bb86938332b32c261b6823696696a274acefb92ee00d23f0d8a00b44bd9068dacdb202b80d9838cb3411454eb52e377cfc02a0eea3419613502151244dca915a29add18db42b492c32d248fcb3642363181963b96083e73926afadcfff4d804771a54dbd11d6b2061a14c3a28c2bc3a9d06a8c9e01ba73115019af09e8e5a86a772799a384753af0d8566e9ab97b4}
\pessHexLine{0ac67b8f6fd7b3251b71f76fe9c0fb1eedc56521972c5151a5118a4cc09e36abd61cfeefd16ccaa8e6e9bd673fa412434143c8fb03cbcea48ace3033cb3b2cdfe2eb0a1d8155cf82a43519460b3eb079f572b46d4f42fd0ed42e714d1716e98aa7d0aacd8ae1b840ed38043166fc9ed5e1919d84a13c4072f757e6a60a2a42b4f5bc260039d89d749c1bc2b9b9db5bc120f67c24b5be5d5b1a5a5087fa9159a3}
\pessHexLine{766c883e0a7c9828f6ce27e191f37daac9596883748eaf916e7540b00eed173abef8d3770ea7ef1e7693c32925e433fcf7df3e98bff5f6e4f01d1a737326380c27e6eddb4e8e15cfaf90a07ffd22cb068fe399d90e21628e87b97db887877bfd03c59ed96e0cc41442d7ccc62f1b4afc93e31915010f30e584424b721fc3afd7c99853773c2364961ccf08dfdc3d9e8d432905d19909a4788849c89196b63381}
\pessHexLine{20c7f2771d292b26fb86b57f1db159ce850d018378575340d69202ca40b7776b24121e775c967c354b5ebf4b16e78b68add22e8358d9bc9767407b28cb7b5ca6ae90d744481d320507e07e357c701aca5c1526f05353497cdc84aaccf70a25b7934996f714cd5e8a3ccce590824c96d6f9d41b1a4cba4cfb28ee42a28a5063d95e1359b975b85a3664f01637465d85422acf55cb7df011c2c075b3b9cfb5019d}
\pessHexLine{69fdeb3bf27ae9e1d2243ee527766f3b4ae94f0f4e70b04fe93de60aa5b10d48fc314c5038dae1e9848cc908111ad8baa1961dad7350a432e3a0612abd72b58d9090dfad2493be7e19809e2b45df66d40a7684b2faed41382a5547e823cd18198012826109ad72db51304a640213b85713e7613d71600451f83b1acb6012a20f54268bdc184533b7aef55fbd3c9ebd7a3961d766f73391cb64933d7677afd027}
\pessHexLine{603713289bf81c83bfb03db8798dfa30a95a91ed81056ae79cf257044e61296f3ceb736cc36f55c7e84da3bd1d4c6520951ed72f4d183e4d74fabb615c1266dd2b812af7ff98fb164a9b381943772020bbded319e32af7767e5a35aacb8a47e6d7109839d45956bac9a69b1419a5c64d90e15f29834c7e6693a9e941f30d6a81dc3711ae50e3e20dd6ce5602b67b1c21e3dcbb777c1a1e61ef8953fde04a33f6}
\pessHexLine{9e71e3574bbbb9014ef4733a969c2e7dbb51f60618fb0a7cbd33b7f7c69ef586c069d3c5876e796060d9088a110a5a70fb1dfbe4db8897b6c5bef96b2c287f8d3c561cd372b51d2cfedd0da06f6ec5fa8be3d9c239ff46bf6824b69bddeddc56af03bea0d895ce62faf8e7fbbd80baac798073e6ec42f016e343d4fa741abe91f69961f94e7d45881cde8e33d047b53072450db767b13fdf40c8bf12e2f45a47}
\pessHexLine{2f469ceea2ed210e06128c21f6429581e8131cb2b8f354c124c56e0fd8367a5367af851dd49d4259a6fcba62cfafeffc1b504b030414000000080000002100f36422a3d1060000221100001b000000486973746f726963616c2f426972746864617942696e2e6c65616ead574d6fe44819befb57bc9c70673b9dd99053768260481087d5b262f6d052d4b1ca7675bb825df654d9c9b4562bad105acddc00891b}
\pessHexLine{481c90d04a5c172e39ed0fc87f20bf84e7ad2a7f742733ec0291a2b6dfaaf7fbe3795dd57957ca286abab45419a9aaa94d4bbf50b6ad8dca44b978a14c5be462bb77e3d38b972f17e7525bf9d37283ab6d51fd4a5ecbac55b58ea29f5ccad74d6de58a0297ed4f8e0e7f402f65c9af7a43823a2bd75d49465a95779252a5696dea8a2a61364a8b92b2fa461ab19124748efb8d50e6b010b6007b94d69dce17f4}
\pessHexLine{592129574e8130db39354655d23a865eae30f82fcbfa56e6d4d6944ac8354696a20541695c9251ad25ad9556ada4d62851cec97629bb44b52eb7ccd63a45b629c5166c8389ce0cbba0c3a3480b686e44267d803e158d344304a3ba919a6c869f9c5ea8cd2f71281067eb0f5c345fa8f03084f5a5a89a92bd8d74adb3ba6aba56a4a51c437a23602d533ebfff9a4ee9b36d230fbea0cb9f2bdde291eebf5e71d8}
\pessHexLine{0fe9677d24eb353c3152d2ab4e98561acb14f6fed772fb434b3962b6d12132d066695d73e8accb4cd4d4107cabac1c52e33330244a6924c3f9455a4288ae5b0e38c8126ee652b72e5408666d64e5f9649eac8d700e51dcc08b8fc52d2c9fd1e7295e1e7efbc72f282ef8f1193da7741611fee2c0092a1c7ff8ea0f0497ad6c29c62f2ecd28beffc671ff39301415bfbef992148a6451096b295e779a6ee9ecc7}
\pessHexLine{a470f2b6b7866e67f4f0f6af74ffcd8c4e1df38787270710c7c447ac3f3a88d353567374e22ec4f12866910993072b20eb8cd22de4652524707fe1b984c94b3e19e4150a41f7ce2c3aad6e6822ef5ffff813780a7123a958520c3b4fc10d360a36d0213d561fd41259f4afafe7cbe5dc294ae4ab842fcd7b8d48af3409eb1d487c9e70ed958ec475e569e897b9934bf489e07bb64dd035b065eb54718373a3ef}
\pessHexLine{5b9494d26980f18f8ce508a6b3d5e0a5c4a5668181c2adb8f4c79c8ad1a94ea342735aba17734b97fe72c2eead1c1191ce829d8993f0f0e6f794284876b532272f2fb86bbb8a0dc48f4fb20213d2b2e713aa49cd06a167f87716b93bbdf1956162b3e07eb3058c4caaae4cb87ca000ce8c3504c6dc25e772b9fac839314d0e4898a7aa5537aadda2b0d3a393d91020c3517ce6938fee0866c8d7e8a7a4aa9138}
\pessHexLine{64858a74b89feadc8574af8ac71a7ece15e51be06437d2a269503a318253af9d2b78f23f6bf49d383d1b84cc100fae8289d93e581ac34cf0640b655899456b84b648f498f3ace221f01edbce42e0c72bdffefdfbb72171cfc9d72ddd0ea5532c57134f1b83d1fcba7594a6b3057d52fb97acd6b6355d863147cf3fc2f4d0ada9a970cfbd8351900867e6f40eac7449f0ad252b8cc61589d6658807432fc78def}
\pessHexLine{8f015e865aa14a8f900c460090430c6dc096418a19f0004f40d6ac756440440d5a55b364ebc674246ff08ce200a664aa858b19d00be36653d78046051537a2ec009fe80b568122ea8071965108910440ef4cef4ae86dc2bc0914dabdd95d0db3db3ac87fd7acae4269c42542a81cc68754616683c6639f135ad64c08c79ec42ffd743f0ff81057ae0a0e20ea83fee5eaf8607295fbb794231840c793839d31e1}
\pessHexLine{0d0dc6734fbcf95ba8bcddbfefc20a0d459818715aa301827eba9ef3f5b77fa16b179aff288bade0bb4f28704e06c88afb40206e57c747f1c941fcbed03801d13bdc19451d1d87e69aa8feff80dc4460e0b8bf63965177209f4fa94fb812ae5dece8bbbf0b962f5db7bb39737ff76ca824af6b1cc3f7773b437798e85268aee2bb5031032efdd77074b60b46952bc7114a9c253bd8953c0d5513a4ea0b5ccd16}
\pessHexLine{1ff686876130c1d231bbbc405cd1b12fa1f3efe84a62797f94ef01d8894bfc7a3dbec6b15ae3f80c344c12cd5d2f4bac94cf664866a8e1c188711c3f727a38f7f317ee7f4f8eeb0947ba65a894d6af1ccebae1ecdb7ff2d70086ecf5a4fd77361c88f7383609feb1238b3c67b8c4faaee526316a5360c4fb96db91efa45d020683483723301d60cf3bd60cba3c9f4f5d644d8c0046a5bc44f05743c87e56aae6}
\pessHexLine{f11ed52cb096e0b6ebba251ae603df2663ec39e70f5ffd6e604c1cf061b3c6b5d96a5a2398fa13694f33c3be1d74ede955adeb684c8a47e3311daedf76ba7708185d5ecc0bf83ac1dc6930f9709220978536c1474a31ac4f460253b587a65ec9a3b8f8904f94f835852df3a1b83a0ebd73d0cf4ec734b4856f8a785f30f3f18258df7279fa9f75fbf09b2ff777a7d1cce3686f12ec084553facdf26216d6aa78}
\pessHexLine{b2a6ed57619809b137399c8175dc2de52bb878c15f17ff1314ec2d5a7de610f139ed7d87aca2b170a09e5fc3d699ab1b7644add74f0408cdc6905308bde1b97e753c45f40ba405f077ce7eedef9f4581ef637c97f2ff535fedff06504b030414000000080000002100c4a3af6d2f070000b21200001e000000486973746f726963616c2f42697274686461794275646765742e6c65616e8d58cd6ee3c811beeb}
\pessHexLine{292a27931a59b2b533176105248113cc42decd622737c3e636c9a6d830bb9b4b366d2b3f40d6c86193ec71720cf612209b27f03d0fe087d093a4aabbf9234bb6c7074b4d5655d7cf575f152475da147c342a9bb810090859eacac07b511b5d898415d35f8bcae429db7ca16ac35482a2bfbce077a5aef92578a59a274668351acd8e7f01bfcf39b0949546dc70880b9d5c03532964e28ea750335916f8b849d7}
\pessHexLine{dc40a62b30282e99da1c27ba28448d66ea11abd68de4ca4ce1574501b16e545a03ab381a51c2706bef9af3d22aeb1b5ee59ca550b28a496e7855c30d1a8a0b3e85e3d948e1c3ba640987af7ff3e1c3f46b56f2aa8d893c3eb61e9b4aa07bcedd5b6172a01015fa0052a820dfdeff6502db1fff5ee8f5f6fe5e6e7ffc470889568609859ea190aef1dfa81437dad453f8c280a881a31dde4678276423fd0518b6}
\pessHexLine{30bdbed4189ac99902399b5b9f51059fc92e8f91d30b249027b080ed5fff1942904bfc7a029f830c613102fc2b30ab2b582c617e15a0e34e5c4ed1ed79680556b0fddbbf41c2f687ff40b00212b432db1f7ec6a79fc37cbc0a493fdea078bc891256f31a72bcc78991b23587affff70035e205b42a367081d745fcbba8e099817c82096d78a4ab09152ba2c3a5bd9fdfb1c440f01533d382476408723955fc28}
\pessHexLine{9ca2a5fc39ab9558e7a8862a3a8b9436d19a431e0e4d6e7ffad91a458b51cd8b0c1df19627bfaba6425510c41b6b99c145a96fa3ba499209a9c8a688122de52534b5506b6b13bc8b26ea0c42a0164b1986e1f6a7ff3adc7c43c0440d5b6173ab2167c50d66abd094330619fa85a5d65987904c37587ae5140462a3167fe093915049d174966ac98a82139e9ac288121b4c980dc4cb5d68e05d59742b52846a10}
\pessHexLine{f788a0af735ba618eb08b1fdfa761c04c167e3f8cd67e1ec6d389bfb0a83967ccd5c2cbf254795f36a02df26d4556ccd23a3a3ae31bfc54b6b741f5fd5fcb8d4c54669295801944a5ee3ab8cdcc3464c536ca68a29ac92e8fb2359d9ce7522a2ea3b1eca4ac72c1605053a504867abc3ed3094ffa304c27c02293c3ed844fcebcfb68641bef2edb16a7bc5a39f8ec6bf337448fc21a1436a0f2498d29177c7c7}
\pessHexLine{07d743418dbc488f8d7d9c8cad7d5653973c3e8c57adae6bc9d359307f374ec6c1e99b340cedbb408e83f9dbd9fcddcc84e1d51c054ec6f4ec14cf6fe4d57c1c3c3ed0abbe13737643702edb7ea717f96a6a30c7b5437a27e45187ded195728c5e7b37a5f381743180c47a17398728865e1c05a829b0dbe8c3769c527cedbbd0454fdd844340603db00aa137b6a46cc01b3228430aa3a313a8dade8a5a773ab9}
\pessHexLine{9444103474237e607e0eddee9805919f2075846d9bbe204a1579e266ef67b4eb96cd1dd5f4d36bb36c5d70f20b041e29cc4fc2b19c057df6fb2ab6253af5657402de91de4b2b99095ea411f1151eab5bb8b004caca12593148c50d054d1f22cb88989fc4b917f774de01a46aebeb92654595ae64a41ad9613df001f964b8c0e0184edb16c8f5ad17ed81b507095508c52a1aa78ecd3d38277975e968e7439365}
\pessHexLine{c86f3467dd82903062fe7674b60d7fece65f8c704f70b6d801ad34a4bce42ae5b4946847aa8dba56fa56591a3baa7719543bbaedf81709dbaf23f9a6d4f808597b3a7adfcf65633799b4b2d4a6b282d192d3b23a31d95947e4c7fc0e7b3119081c262e7761e4f71fa4ae18396945057cfc08efe14b38475249d0302e4daf70999ffb8ef24f5bca0ff2b3ee784647b4eb641f3ffad2e5e75d95cf5f60422fcc06}
\pessHexLine{5384f9876d521670eed9eefdf84bd436b8b871f38418ed9c5b507cd627044beccdb8a2122b2f5d0edc124262b486382104c4f6fe7b8ae9e48458946ec22e3cbb7253ee1abf93eeb80bcf2adcbfa8f0f8f16aded2f3b97f3eec7b9c90e3e01ac3c577bb0c1c9f74b98b7ddfb610ef64ce4e7c0ecf9e9360bd15f68c4c423be102de0d42e8e3a51c0e5c437e706bda607d455cfe0972bb4a5809daaa9a18672a25}
\pessHexLine{cb13977326c911ec6e2650a6dd4c7989576d410ff26a6b929071e6caddba39a0828b01f760b2a6344cd037ff08d7c00a1ffbddaeb5a8b3ecd9a9e4c8bedee1a49ddac38151d5457ff41429bb691e2499fe1cffba3574e08c5f4fd962893d1751549dc61e0562283ec72ef5bb81c671d76ff16bb94330ee252e7e92b8a67c256f78e130713ef0c329db8b25399ae00d939d617030e9972d083b802c81967074ca}
\pessHexLine{7d64860800d98ae0601136df89e3ae43e8fdeb08b560f8aecdd375f8c925a7f9bedb599f5674a293c8de892193187e100ac2e76170b75ba7fc95a5cbb5f25ea91c117c7ab1f2cb11bc52836008b173da3271dbeae660bf4638865abe5a87de61223378ba97b86292b1ceb2d5f5dcb71a9f0febf3a43aaf566665db71353a9c10bcb4cf47fe7c30ce9e9f6e4f223adfcb7fd84f8ba3979b2f38d402d8d5387411}
\pessHexLine{507bb5deaf73bf4ea21b63b33bc80e8eb10369c82736e3137477d8c9b2d3ddeb645a47ade47343131379d08d7066da9d9becf81f037637d9dce0b28a418d46b8db1dfacde6ff504b030414000000080000002100c8761ee621090000eb1700001f000000486973746f726963616c2f4269727468646179436f76657265642e6c65616ead58cd6fdbc815bff3af783d85f4cab4a5b817b7eed6e966b1c16e9b00}
\pessHexLine{56e183e11546e4481c851c322465495e2c50a08b22bd16287a5a6c0f057603f49efbf69e3fc27f497f6f6648511f8e13b4881c9133efbd791fbff731caf2789e4acf2be6e35445a4b2222f6bfa4255755eaa48a4e11355d6492c56c35289f461b22f449578de6fafe4b2c82b794d8ea19251ad72ed794787bfa0a73a3eacf343a9632aca7c2cc62a55f58af209d589a4b19344552da6b24751ae63c5cc22a55c}
\pessHexLine{338957e44ad70b55498a95912bca1509884b703a4de7a214ba96b20ae93c4d3b672859f129d3329f1755cf8bf21b594a2821545919fe6a1e45b2aa26f394aa48682c96921588d279856320f0f0c8d32293552122492f9e5e5c842f4421cbc67ccfcb0ba9c18caf989ea8e9736c0a38a9b21b9f495dc927ca3d9ca753b8af4eb20b9115a9d253cfd3382ccf8a792dc6a95cbbed46c0fdbcf2cdbb3734a473baa4}
\pessHexLine{531aae0a79f02d5d7d0e6fe091debdb95ebf0cf1fc875ccbac806bf9e53319a998653c7d85778fd6a4e75dd2f32dd2edf7cb6b0ee221548097d275b46ac60707284350aa5ae9a82638bca41b91cee1f705eca431c5b252532d6a78476998597952444948c3642398aaa25a564c256a620a4bfd08f15b6813666cd5a29cca3aa4673565707d29eb79a911473094e98a4fd4082608a33c4d150730a4e75a42542c}
\pessHexLine{118c58ea1ab18fe356141f1b9762a17b1e6006ac2d72ec1416352f37f8c056b2700b11068b8618a0444f292f6365acc8649697abd06314ba805a8041a3b294a96073ad0491a6f942c60660383b2f6546069fc881519d8f5a13c82f10faafc402e10ee89b0c3e7d8985bbeffefe2df94986c763fa3565015ec6ee651c20da447e298b0a4b083b8274f797bf99a7b179ba043d47080b90f5fa4fa47af4f95c9b78}
\pessHexLine{84cff48c7178239d081538812eb45d91cf740d51b19a4c905af0d3e93e31960f742fe50a14972da7158b107f69368c2234eb11d3b9b36916d059032ae5386cc04fe11223ea79511b4f5dd27ffe01d3ba4417f91c796e452fe8b6d7600532ab3c93746b04dc867dbafbeb3ff13d00e58fe67c5e3b734f032732156399aecf5dbb61c84e90511ecbf5eed0fc7fded5f0d2c96922ddb5b9083301a4f893b966f57e}
\pessHexLine{433fffdb6f9465dd502924a87f3212084f7fa6658fdca18b46b7057c44cbc6bab50f830042fe457efff4eebbef83a3fef1b153e5dd5b83a6ef1940e6f9d810be7bebf64d89eda8a98c323363d58ecaad0e50a0799e059b02c7f39853ef947c578fc2489431fc64d5f87ac0e4ce48dfcf8cbe07be3f38b19a0f7e79b4c137c412efbfc49ffff860fcc9e3e0e884d76c9204ad583c19a9290ec7f1675be70f1d61}
\pessHexLine{4b533c6222ee6fbf872b755d859c307fd46a9297d957c6387f787a86c817dea6ae8313d6b20e70e8913f383e58eff4b1fa897bfb7a7000e73359d0b5f881031bc551040cba0286fcc602f4791498c038916403640b3682c4c84122f80e5d663dec87fd20cccba769255b36c73862a6098ae1a52db02fd03e6d865af0c54353321bfcb7f2da27b8de3e0ed8d6b38efc260591720fa7209b3e5e813b4a611c4f21}
\pessHexLine{5e1b4d0e1def6f86d4edcf8dd31a6cb8c588172d707dd594b4804dc553853633d7ea269ca8b4464f337e9839aa3113dd9b991f9b974e9d699ec76b8ddea345ab2b133d3ef0c7362d4e6c7afb9139c9da6f01dd9c5071e53a4353e371c41c673473bbdcdff67bc46fed66ef181bd5846c4df828530dabe9b3bf6b021846498eb111d22480b7b9ae3070f94aa3af3cd3180d75c4d5723db6b48ee3e1aed1dcbfb5}
\pessHexLine{e51739c1157933aef00d030ade5119d75edfd86c97202c11b653a918add188e192c887ae5b06473ab8d73b7ec22f288daf5f938d832b39b4df47568145d3e3b6dcd5c2dda9962c9bdc675c60d4185958845941c92c08072106943cbd91a3544e6ad4594cd498dbe92a91d7d6f7fc2ae88a4fed25cb6b37bd6c0763541532c2698d4b949e7d8c434ee902eaa1f73fd76b0303f21b87b4462153cb1cde82d3524a}
\pessHexLine{5292af3ab6f699d00663413853194243502ee84abeea6d6cb2806b1e1d93bea1914b8171d40d388a7cdb7e43f670c8f6242876d52acb1a1b93e9960d9d7663126ba7d329136593468bdd50f182bb6d8c26a530f310214ce38e04e7107fa72553536e40e482283068c3e357518f76e2bfb1c4e5a2876a3b9723dc6f9a10b7e3469b860e0aac7f43e45749beb8c7f0ae5e8b0f2e3cac7dca9331e2d0665852196f}
\pessHexLine{293ddabca7159d9a8461c1ccfc2d4fed26dbda7a9a628becfafa5736d4a32c8f4791a8ea8d0630c295b415913d72325cfb7592b6d8933524d829a9dcc4453b9674a691da3ae0bd7dbb08f6e3876bf282fbffeb1f5bd1ff8320a309cf181d405a5759f880eabacda1a4e2cae7de25fa3b7ad80f3fc5ea06f563c45ff96484f4d6723a2ad51421f09125006c528729aee9ef21fc746489ee7e7863a4a3b644cebc}
\pessHexLine{d14e3699e96208c01aa5791dd1d039f030c23f4762883043dc608a085a5167d47751b470c025c908eef17589ab213822dc29edbb5ca2aed5b858a19b5c37518647249334156e4fe7f0137ed970738383bd59605b4c270fcc38e3ca3e6f42ef05869c7588f2712d7016bc9f4c7b89a184ebdc38b3a7d8ab4e8d03d33d2d618a96b096061651140041cc3f448cec30e87fd0741b18b3dba996cc144b76767523fd}
\pessHexLine{8a906ac8e31b55af8287de2d0f5a03e72783c77d590c3dc41db49909000fc8de26bccdeae4fa1346dace62d3821182054f936682dd64b19745c367c60a88fdf9ad6b54b7b6d338e7db1261838ca6dcc2e8d6900461bf43c5576c0c9f06212707eb29a4e17628a0ed5ae40af2637b77b8877fabc412cdf5244fe3567f9beb0e21a6289ae187fdad6c8fe67ec812d9bcc0960320622af61a6ffb75a26c2bb68872}
\pessHexLine{c26355cdf8773a337e008165a7cb2f797a49b6d15ef512fe2c77c16e7434285e6ef16072e1cf7b7956fb0789c648aa009d0ec960876446252565ebbdddf00e58edeec0b14d36b323196bda4bfa9672d0495b78b0fbab89dffc0602e5ec6412d6a5d06ddff551b5a6e57939b5a8dd196770b1b20ced8f29300197ad607f104d38567014c029ff7f41593d1c9475a371736ed5730f65efd391fb6c3863d32cd059}
\pessHexLine{ff34bd05d67507a47b4365679cfb80f02152cad53d525aacb49e4edc2cdb20cccc83ed34bade755880437c28d9897b37e2dd6b0a44351e813e08af2775cc7ffb7e9afe2f504b0304140000000800000021002c491f58f80600007c1200001c000000486973746f726963616c2f4269727468646179486173682e6c65616e9d58cd6ee34612bef3296a0f41c481ccd9f1d18983b59009b2c06c56f03827c3115a}
\pessHexLine{644b6c8564d3eca634b211600f8360724b02043905098200d97982b9ef1e03f821f424f9fa87a4284bf3130392babbaabaaaabebabaa762e933ae34150d6d34cc424f252569a3e154acb4ac42c8b46a2d269c2d6235104c13f2ef9b3522a7e459e5ff1580b09cac3a3bfd198898a62996542614d919c915e491245c24b8eaf425359899c536e940a6245423ae5a4eaa9e2d735e8418f9725094fa8e24a24358f}
\pessHexLine{e802ac664d1473fa92f35259e18c4d794689cc992868269e416295f22230b43885ad8553aa68c9aa7544470f8382615ab298d3f8f1d3a7d19895bc6a8e190412fa49c5f8496824e6ff0691c119ca113ee685e2f0058dcda69f3295baa5b36c0e87e9347fcaf23283894150c8229679596b36cd78e72918262b9e535d8899acf24909af4d72a614dd9ed1884ee8625df2075fd1e527a2d018d2d955371e61fc99}
\pessHexLine{2c785eeab525b493d15540f81b94d8e18c365f7f0f0b6519d2e01a0ba3ad8513c7e7d53f612b1a9cd1ff7fa4511846d68cc1ac2e48d3e94754928e1ed1e6c5ef748dd17148a7f764cfbc50490f7aeb23bf0eeda7345d432ece3037218571c6352943c1b914d7110497d14c649a57547aba3e40bf063d654b4e297670c632632c83a12f48c1481863951268fc9926f6012904365daaab565637b253233bb5b2da}
\pessHexLine{c85ef765a78dacee64552bcca6d6dbc67bd604b78fc2c21fbfbaed1a36eb4d366ddd8921fcd9f8865a535b7d6a6835562bbadc7cfdad513a2437f0bf98cf2a7e6d43e7b5c3b292c99541e8d10e42010c3965539109c40f2ecee289c5ba6699212575ac1d546b15d13f3b64060ec540978881abb98053582bd1a27ec92bc51df88ea010372e6e38767a7ced141850062b596709c5ac066b21ad4519c0e1ac118a}
\pessHexLine{ea12f8a3a9ac8bc462b7414f229180f8c4ee32e94e3418d339aec4850d6d9eff106e4164bc8d97738f97d40066f3e23fb81e7377e3219591c536a093569e5659daf9902a4fb3b2b7352d0dc3f3dfbe026fc131ae69f3cd2fb40ce9f689a5fc60286638581ed56154307d3655f4211d7ff1642f12c72696ce7b482c2b048fe5246cff1e0d0665153d8a962c7b80c1b1193855a1b3c544ddf26df842d8fa9bdf78}
\pessHexLine{307872b279fe53480f691cc5ac4a4283e76ef1dc2fee0333be63bbcdc46cf84ee7c189de6bcd3c698cdf5d3288717cc7f7f9baa56d3811b1b2ccd664d44e725948bf8a345a9928a3d42f38449bd835d2dc84e604f1c54c21aad444cc6611d0d870f36780076d7efeef01c68a06c93299e88aa1fc0d3e633a32d3bc06ab9823e74c68123a6de1b07581dbf95d37ccf8acb7dfe6e797fe124ef1c159eed717eb7e}
\pessHexLine{13d263938ee0d16ac79ddd3c6ce2a211397f4b111703d60067a5311655a98f536b0f88b004f833d0498187835ce704247aae3660b7c2ecdcc5d70415b7e073e3930132381a15a1c512c92d0c02147f61ebf0eddd4bbad85365ef5e6e95d98bed4c61261ff3582446fef135e65d11b7dd87f7ae4924c69abb97d0cf33311746df09e6dbe5d8f52bedea459b064c2ff12f9923bfaa68854ee2f3e67c867f707172}
\pessHexLine{0ad6721b4837e64a5a3d37beb4b8fdcdec14df6dcd26a4352bda0a3c247f5a0b6de3933dd8ae8b99447ec6b19cb419a021d3e80d354ffae03f7deb33a0894437d402a03b8d98bdf140a64815f4087ca8187fef633e96c5bca2477ee64bea8d9f4ed7939829d4ab14de7fa3960f3ff8c817e2f4aa3d5fe92d7716af8cc59b17df112af1b6e1abad0dc1834666c7e43d9ef7366efbcfa99a343076fb958d6abdeb}
\pessHexLine{ae3769ed27871d971df75db67aadcb567de704099f21af9a9ef8366f8bde5c9a8cda44b9afc703fc521ede47815d6ff030b87104548e161dfd0dcc099c065c58d83486d633c2f8a5bb4ce151e0da9fc7f608aedfc9d99a5c4743e81bec3304cf82e6ad807624c1a1ba17867b7ea09f5269e0af64e781625c8996472bb8a69867fce84bbec61a96d89c939678eef8fa91b36a2e0a94633c8002460b29ec6ba7d7}
\pessHexLine{9a01632267da0adaa78caca0a794857dfe4c45af79eb7546a04d3a9ac061b6aea597a3fefa1db98c75f7caeefb93e994acf9ae5912b400206c23b4b0fce556d25a75f7b3b2b7d38c17b61da1bb576d42b47b0dff6a6214b6657371690fea83e25e42eccc72229679751fa5b60fd9b26cf794ef6267702ff11db0d6827a71f028ce637b4c6d7339dee1ba425b2e2bccfef7ca3740c21a6020cc10fde8932eedee}
\pessHexLine{c3e6bd95f37ce2507505289888db2a74e54197edb9e1b0a7164749c5c22a6f0b47db37bebbfffa3eeca3be9b2d76127c93137a79f050c3881798b3fdc6b47da918a68ba6d3eada47f1becd48f79c675b471146c73bfc8bd7f12fb6f9db86133a22d705423a52eb3c1f62a933a5cdec072eea00e40edcd84e279788a5e9e4cc8f9cf92ecb77b41ef9fe66f7345e48b0e6b3ef5f2d7f02504b0304140000000800}
\pessHexLine{00002100a437403c06040000ae08000020000000486973746f726963616c2f4269727468646179496e7374616e63652e6c65616e8d554d6fdc3610bdeb574c4f955cad9cec7151f7335eb828d01a70803d188ec295462b3a12a99094b36a5120408ac2bd0668afb914e8c71f68cffd29fb4b3a24c5f5eeda40632c0c49c379f3e6f10dd9cab26f308aba7ed9f00278db4965e08c6b23152f58937dc195a94b36}
\pessHexLine{7c296f506179b0f0fcf4e2227b8242e3e7cd8a324cddcef912958ea2cf2e71dd498d5730a6682c0c97228a8e271fc00536f655acc0d4084cb066d05cc32b6e046a8d1a2a255bfa0eac303d6b800b832b54931738d0b3364c1498c1e43812ac45ddb1023d9773d6a10a9ca3487628e0617ec793093ca5da37ace92d83321407a6141b3408c4124b580ef0bcb0cdb315e646e6856c1aaea991e7806bd2092aa922}
\pessHexLine{a4f81048822549603550ffdcf01ba495052167b6e040f84862d8fe099e0ba740a7a4ac807ef412b1c0f5430dba2f0a478a089612843450334234129608856cbbde78964ec890e9b4a12f52611b78e586d33f859d428dc230cb4cc3f70b98c1d3a1c3a31fe0f20916bc64cb064f5fc2e22a02fa8b4bd93262398339098f061609c4b6c3192c60f3d35bf84a18fa62176c7efc859e6afbe893b282a912363fff06}
\pessHexLine{d36722f170f59cc28fe0e3bd25935026e32de96c154c5c2481994bdbdcbe81f8da93a0621f3d4ea852bbade936518fe19668fde568b954aa1976f62efed6034d9fc5d7330b91b89c45928e299620adbbfd1da623ff71a1fd36ae79af067cf691a37cd41e3d84136f6e5f034f69337b619c7946c9435b3c2136d3a35db207c9d0a45bfbd20bc56f0388edc162c63bf1044ee00e7b7642f621b8a2615adba1a7e7}
\pessHexLine{8636bab2113266c51bdca14551e7c025d12d8923a9fa35d2bcdcad20484abe091b6f61626f1e27494e80869c48a839e4496614131aea2df05970c8a99b9a73cf20f333e459c5fe25c797b943d4fd72affee6d77fa09e13a05c1a27c2bb3faed35a605a2fd35af3ef70f3ee4f8b530eace4851b0c0216634f67f35181d6d51aa3d77e43c79093efd19ee30e5470b93bc95295a84edbe5b7954d5155439d4b7ac7}
\pessHexLine{b2a4737017f69e912d942f388a15cf7be14ed36c0b90910686c698140d42d62d0d7fcc039add969136770e09dc0ebadc239a5b0c220b3cb8c29e9f36a3ea056cb1e1e493300f7e7721b6f1b5fd6e2559ef3a2ef04321fb557dc0f01b29b0edcce02c736f42635f9e2777b605605dd70cf0802462c4ca65e57d42579d4dd0747d811494744945ac6ac19822ddfb5048f4a720aee922f222e5ce24b4074e5e6292}
\pessHexLine{4db3c7a3381d2f5eecf763bdeadbe449a6656b0928a442e84dd9a65e9634f67a925eb143e1c97bedf57862ed8e17dd3a59db2918fdfe69ee7f64795afaefdfae7b36b65fa5f727e90a7a6d6f6637283e853451d259e07fa598ee6540b3933392a4b5e311403443b774286574d6d0ed6de8de469ac207eef3ff00504b0304140000000800000021006afa6ad1bb0600007b1100001e000000486973746f726963}
\pessHexLine{616c2f42697274686461795072696d65732e6c65616ebd58cd8e1bc711becf53540e01380bee08d6910a8d48518c3540cb34b5c10a59ac07cd9926a7e3f95377935cee42400e82a1dc6c03864e810cd807e7397ccf43ec93e4abee19eecc8a4b48301001a27aaababffaafae5651a5ab5c0641bd9ae72a2155d495b674a28cadb44a441e3d51da66a9d83ece97a0d8ac08823f9fcbcbba32f2829a5346265655}
\pessHexLine{65103c38fe039d66926a5dcdc55ce5ca6e499556ea8548242d2a4d22b12b9193dd54c7b55685242d6b2d8d2cad60084a9583125a4913058ff31c1bac50a54c291773991b125a52aac5a624b10032d94c2a4d0ba58d25071939155499ca5ae2a7b4ac5f55a6811728ca946a91a640b4422fa56d243010a5152c928d6a4995e7cab056f36a55a6111d3f084a514853b335d3bf3e7f1e4d452d75eba220a820914c}
\pessHexLine{827f527aa2965f8229e048e3194f6569e413489a32fc893059109455995445bdb202726f1db986031ce5fa846634a2d36d2d5fd1f967702656747271bb9e61fdac2a6551c3d9b30b0ec2317d01cb54297275a5ca25552b0bb3e1b9b9b25ae8adf7d6b1b162e96295c874c55eada4a1b2b29464a204070e09fe51410c5cbfa16ae13cd471b473a5a3218259e3e53606f01558959605c71d6e8e5d22143255c24a}
\pessHexLine{1a9cc2aa13baf9f607675b48e7376ffe496a48ad59d8a0c28b80f0675063ef042a9c84343058375b99e4b6812cd73bbc99fb9deaaa0e69e401d8d75f540572c1441b24f1df4a05a58a0967142046e319200a7529d353f83da753aac984615408631c023016ab92ae68fc2941d455f449f4097e1f8634fe7009b5077c0fca038dc634df024c6fe8dc793df69bdf53cb9fbf24db205c02c18643ea1caa4167dfad}
\pessHexLine{ca4595a7eca808258be402cda0c6a92af32d9ddf420f1bb7476655c4462d0bc1c7455d631b58465ac74180979af422071307744519c558370933b879f33d6d8754471ba9969905f7882396852d61cb8455eb9b0dcd5a97c08e0c711c3b3876c1cdb7df752517ab7cd821e1330679d805770466a01850066df635d2628e4aec7a482c5f725dedadaa5d25e1c327cf07e54ec7a413b6a2f33d38a1dfdec2d05d80}
\pessHexLine{33b196242f2d33af5fbcafc68b0bcef8974dcebf003a4a6c74ebd431bd6c962193f97b878d5008832aae1f358b978f5cc06391e7bb807ad9f8441e614d97fdac3864f0b063d9ae56a344e834461f4987f44c587c1acb01e314d2e83f4120e6738d087fc6bde3a966a74ca1ba8f25ddbcfeb1ad6b5ec194fffe4c5cf25327818cab675ed5d15ae42d986ba2cfa5b5906018707608f256f414801c902048e5c2b7}
\pessHexLine{330735d9a7d66d3e4c392aaeebf9fe53e3f70dab5847ee784f9e8b8403ecc9654dc0ea54b42b65672b17f31e6bfbb9350ddb13e34f9d8c5cdacf71fa99fcbb4431ba136cedcdbb5f1b653da98e101d5c46761b46a58cafb0f9e6dd7f1c42073d0ebd4fdcc953be7e1a9fcc0e79a577f9f876fda16ef22eea0792a5b58e3a5c7afdd04d9b3bc9ec8cc0649358bff7faae0dafe8daa0426aafca2b94587dbfc299}
\pessHexLine{6e78daf16643d20dcfdb5b88cbafee9eee6daf8fb0fcd72f2c1070571cee7d360fd64e9d5f42afaad78ffd80eb55a52bd9d8ed2e1f0eeb11ee0d9f23d8e955e1f2e31688f1ccd914fbabaa137ecfd18ef3b04fef9a73f7e0ddfdb4f683c65ffa33929bf1782468e7bc66acf1860e716924f92ae599843721b04acbc04f23ae35e3402d87bbc18247862566bc6fe4164e403c3157153cb1568eddc4b8376c34b4}
\pessHexLine{3843eeec8bfbbdb9db66c4a4c909ef8cff5f5e5caf69e3e3cfe9587201adc1fd89360d5c8e11724483cdf11a452cece3b9a13fd1c3af27bb29a75fb76c7ac6f3c2dda1a35719d801339ca65790373ec06df420a7f2603019ddbcfe77f860eaba7f78b423cc3c617725756e962ef6b097d5b89263b558746696be31bd5a6f2684bd63e547f7d338d84d776ecee416cb71c5850d8435fd11a6ba93479a7f47dcb9}
\pessHexLine{46ae48c788d7bddc70d8edaefde183ad9497a890e6b9113b5be3dbe746133ab89ef30071f7b5f67989891d25c38672fafbe2e25a71c9ceef08a4339a653baba7fce0e80cf8ac45d05466f3c4c92a95604c6090db02348f7cc03c4652a52841de2185065594662375c0ef3040af15bfa4e67ef3ddc79cb0828cd58839c4bb32dddd2fd31c2f92ebb3ddf8f3f1d7ccef29cd5ea9b3247f818278b1fb985c7c6409}
\pessHexLine{7b68efa4bd2ddea5e297b5f3cde0ecb7b7676173c63bf9c0a1f63a68d7932ed4195f18ee71e99c7a469b4ca2ad12b9f2e142dc03ebd8eef9eba6a3b2b9431ea72922685ae2042497668ea2ca85d43e0b13e9380cb097253ccea173bb80de7ffcd0160ff2542607cedfc3b56d5b198d697fd3e40af5711cfb0508be3e46f7b6486c69e3386e564120cb94ffeefbdf82ff01504b030414000000080000002100dd}
\pessHexLine{e0ec7935070000e812000021000000486973746f726963616c2f4269727468646179526574656e74696f6e2e6c65616eb5584b6fe4c611bef357544e9991475cade0cbaebd01bc91833560d8839190005968690ed9148925d9dceee6bc0c03792c02f99604f031f0c587f86fcd2ff157dd4d725e52101b5e402bb2bbaaabeaabafab8a2aaa462a43af0a6da42a92b80c5f16cae469bc9eaaa2123a288e04ae8a}
\pessHexLine{c414b28ed5fa4f52a58f4b5c8b44d6a93d2a088227e7bfa1cf0b23545c5256286dce1bdea1329e8b924cdc084d719d92b65a7ed3e44ae85c96a92659e34d908e719a89e7256b2eb1141bd26dd39405f45960ee43209dc4752d5448e74f821a5aba891341d34fafafc329aca92ed620908da8218e5f29bd2ceebec4668c70b4dbb812b5162f8b9a6c24af629dd310e3efe502c277820e80b176a64aca6c079020}
\pessHexLine{a8659dc8aa695d00089577189b73ba81ef16174a150253c2c4450d483c40cb5c6a414db190860a8bc6eab79a74930b252c6e56207002fc9e48a5dcf954223b9ae6d2e4b000758b64a128698dcc326d114a45e6cccfac6120315ac24c6b74910a7a8ed4c1b3edfbefc6345ad1ba5b782965891558c70aef06847fa329defe00ef45a79237bc7fff176af0ff3d4d27d484164eec6dac302c5f71dc531a7d787171}
\pessHexLine{71b61c8fb10e04a1f902a76eefff4ec58436e12515f68c384944e37084a32b82c3a9ace03a5ec352d4778836ed02f00bb09648b83d44e61dcedab2fc635cb662670b67aec730f8345c80b21c4264df1af82494598fc3466a043eba7c939e5dbe39b01404c0582a51395423e453d49c8d8869fb0bb0cd57785d7511be18a285ac7c8bbd795cc67522d21be1224d2104de890772f3fa0bec558d59d3f496468d7a}
\pessHexLine{28514e1b9711d7fd5084b6dffe4097679d5761924b666bca999f41fa823ea6e34d7762d5967ce0534efa681a26b14ae98363693ae348755b85bad880366c7179e6e4c11477d6b367cf9e6fdfff67fc04a73db522238bbe8de073cb2e04d8132cac62adbd484ffb7d0210c3cf5ab0f182e66bd8494a6871a9c373091435efb823fd4ac62b595b034e9f3a7af13bca0bf3ab32b579988b4479bc10960536d3b858}
\pessHexLine{619f76f8eaf81076fb512245a491e8b06a502d32a13eabb561527527bdc211a7d0dedeff6ba04546cdf889cf288c2c5117876b700a67505bbeb5614e075f9130473a3089b9e231e686d1c1cc284f1962c481746cfff16ffbd4f0c5f5e2a5946fdb662f2f539b959f55465c2a0e13f468725c114130119e0f4a883beea1d4598e19ee3107e13a356c7f86852fc49f8592de0e04b7dffff7d85a2da20da4b6dfff}
\pessHexLine{f811b575914955f1ad1859309b714f943cef2172378b6fbe75a1e92f0d1c310ca02fccc697650f74037099009d3bf6e6b858a2ffdf5bab6b3d13ef9879cef8734782e67f7831b86aec9e16dced015c2733de71901861b102bf3e22b18a1343d61f2c8c2a514547ba64c6a15e579555564b7a2ddedddae7248f6be0353a05b38330826f51af9729f12ee275a79e6a4c56589da06adcf64229e6a70872a5c88c25}
\pessHexLine{9303f080502c1f63225ad3abd0a8b8d650097a8fd8eca82a566810aa88dde4b5e726926e73eddcecaa4e4d9b1d9c8736ec91406364f6b093c3d9369e870db8639bc769c4c1582c648d805e433f14ab0683cd042c9decb078c277deac1b610b0e97b0092ac13fbbda86d211a17b4cba773cf7658e6da8a2be1b06313f51a6c8be4851eb0d2fa152084c76cb5cd402531fa62c8ad3aa4033e0eaa1ba066247b020}
\pessHexLine{8f35656209318ca835dd10cf7dc2c00aa1002a9e56e3ccd86d811a9b0a8c9a2976c80ebea1f5622edb3a0d8ec65fe23243c30c0c4b5f8100699b980866f3afec40d78d1f6629230bb71d3cbe9ed26c6f00f8667f00185e66b7f4b5a62b786e5bd8377efa786490cbf76787d9e1ece0a6dbfd61cf556b1ef37080288b3b8be573376b5f0bc380619886d33b927e7000b9b67ffbeb039de8b0efc371ed2f9eddf2}
\pessHexLine{872c4efab37dff034f538050e993023d7e2c97dff811e7a60b943f5a3c169b899fea375671c1bfefbf257ff6c66bcc0ba34f2bf0526bf1ec5426ecf5e6bc45818ccd27730dc3976faeba83daf44e98d347b911abb76cefc9d99585ebe66ce626293fe531d7f5231e71a66793ae359cfce40b3de1f943ca7a3c208a47c585cbb9c0c0d983fbf48f361335de19eafadcbad4da1b72c3f477a99ded2677e0d08971}
\pessHexLine{ed700a9afdb229082517be3203f81bc663343e24a4f77aa700ce769ba8e2ea77147adf90ba7e8c95d3300f13d511c89e881bcaf1321b02cf95cf1cdf6eb0d7d1cf89750cb26f56ccb5923c77bda46fe36231cc2388e0e790a0190870d8e147b3302b4aae8f62e1a5b80c015147546e628f23baf01cdb6bee079d847526fc009c50931323d2c94e87d9692e47bde5b8b5dc7a1bdc034f34192460f0aec8ac835c}
\pessHexLine{d291b7a7962b20013e742ec6931de539be01457f30b7a82123e21d86c49da4b871c5feb5e293f24eaac2e4d5755ca18fd57736d2a892b53c800de34034dcf72ee98e748c1c67b2b0792d23fe80395d573df7fd98708ad1ee2aef17eaf1c1c205b36f0d9aaa2aaadb6a4c5d85c73deb479a52443664b89d63b1130e02b44ffe39f5079e9f00504b030414000000080000002100e13388a75f060000651000001c}
\pessHexLine{000000486973746f726963616c2f42697274686461795363616e2e6c65616ead57cd6e1c4510beef5314b7996432c696b83818e36047c10a60c9966ccbdaac7a676a3ded9d3fcff47a67d644422244ce0d21214e281c908027e00e6fb24f425577cfecaebdb6134089ece9eeeaaeaaafbefaba9d64e128c64e271ff56319804cf2ac50f04c962a2b642062ff892c54148afa9ac5be0afd6da1847f50207e2172}
\pessHexLine{ff392689283b9d4f4fb0cab312bb603794182899a59dcecaa30fe0b35894259f0b79910548dfe92964035011821a6720c2b0a0595022c7d287039a4e440e1c0d9690a5d82930a74f4c9550f20221c702b22294a9286a90a9c2539a1862edc38e08229a29b160f720d210e22c1b8e723a7c886547a4b38d411b960dc087472b9d542458e62240d8dbd9dff7f728a6a285a373210a29fa31c2e5216cc13a1cd439}
\pessHexLine{3e78d9e9843880c5200fb499435191d9214c5fff009fa7caa5c173c2d9ce30a0164b5e85c30ec0d770d2858d4f607af59d1e55b0be0e55c953ce3217eca12a5ddf646d3c562e5454de425e08858c332199100464df2bb311a1723330877c34c1d1684803333f663b9762017022fabe2b8a9361771336a0cc128431273ba63cae38fce9d56fda684ccb74f606f46b3a52a6e14833854dc652453ae554c69c6e49}
\pessHexLine{b4839325deba201418d3204b4b828876cb88f6e8288bf1d25dde3cdcfe29aa9d1893cd9ec1ad3d1228b05e204a621ef170dd24c631ebb5bffeb4514538b703a01cf509b7b11d61250205d3b7bff76b6dee45387dfb4773402488c25140670759928b02db9a0d61fae617f0f1dce0a3f70a18e97e89b07165fc070bfe5b8f5c3f3fc1a4c7c0f4b2418fbe297e87d0895c7fd5b31f6b1ccf2d045199a29eb89720}
\pessHexLine{861686124d95a9e2862777738469d0dd24ca96fb4c947727c3ff5ff6bb2ace61dea8fafd55d4bf89fcef584b618a6956281bc759a8a14f7ea9609455165f602fc601f5389d5790ee15191483f8b1ad3e054f23d765d17d044f46320e593c594b3d2e710a4184c1109035b24025648a21819e8f1488531a5161a52aafe998164596b70195e750aa9484724fc8024eb631902123bc730e87dd7b09b30e5fe5bab8}
\pessHexLine{ce21fcfd939ed92018625486778cd3edac21cbaaf43906a6cc26388351ca552251d4bb35a92a26555fb2bcf172cdcb72a08b591b04520604e3128d44399557bb8c58d301d792b462f9bea95e4ef42a67f972a69bd7013489356a39697a67e2afce6be6c45f5b1cae6a62996923a93cb761bfd6da6ecafa5c61d684ca8be83fbba7aee7754d30ace8a7968816d51e9ef77430dc64b623d4bd8a6f809f6b58c6b8}
\pessHexLine{95efc84a2b3bd1cbda41dd34ed62ebe94ab52da735b57ebcfca0f9ae545e23c7ed6223c993eb02495038f317a1ad428ffe458a1532c23b0dd6fcb24e122d9fb791860581688defcf9b0af47a439a4a43d248ab13f1623d374e0d66cc879ac72c360bf255b782bc9c7c3724d8a89ae2f1fc656031a820aa66ccc0ffca0c5b3335a3c5a4a185c8f3b8363c9db1d3c4da9383018962718d3e963d93457d9e18c4b8}
\pessHexLine{61ac0e2fd1cd146fdea3b517d59e956d3899befe9ef23d676e4493eedc5ddedaeb1e6bedd94e9b69e50c31c8420c0ff8790b97fcb09abefaf12538669e865b9a10561e9bbbd5794add3bd42b5b2e6bc9c2445358fb98a4dcecbd910d9ea630f6575d78f81016a6d65c97c08c1516fcdc34ce67242e0391f6faf6a10b27e44bd1db16b6ba8b2ce6f19754c62457f58dc543733b5eeec208666946bbf4f9217c0c}
\pessHexLine{bb94d96991d1637c1d38975d9dcb53be8915a564885aca094332bdfa06a447e74cdffcdaec92ae1f8822a4534aa41b975f2ed610ce3cfac1653ed3676ecbf22ca30c663b9baf33d7fae98f427a0b589c39557d3685f1624dfbdc7de00c1f38a31542edc59add737bc1ae37b6b1d72ef7b58a3481569eed681b98dec14bb5675b7b7ec1f6367f5b824eafbe852338f66cfd34e775eb1ce9ebc0ced6cdecb19e3d}
\pessHexLine{d2c71cb717c6919587e3561e56d7a7af7e76573e3270ef1532c167a28cfc512a0759913c1763e2d7dd84747dfa53b0b461eafb77acafe765cae32cb4840d7aec3672e4b67a6474c009b20b2c30247ece71947865b0d2946929610b6b0f656fb332b8be2a445ab6076f23716f2b3ea53f7b5594ec0bd26d7a85e9447a4996666468f562cc4d2ebd338f5e0cfa3aa59f2975399e1b3530e7dd7a1370183d7387b0}
\pessHexLine{dae079674e3edaf75edb9dac6fecb0e7b56be400d3d0bcff7a307b23727337e6d22359a3785c8ad084f5af7c14f234baddc9d9cc49ad258eb62cfb5bf91f504b030414000000080000002100d28201e7030500008b0b00001c000000486973746f726963616c2f4269727468646179546965722e6c65616e8d564d6fdc3610bdeb574c6e922b2bf11eb7d9a4301aa339340d9ac297854b5012b5e282a21622b5}
\pessHexLine{f6c630d0a24560dffa819ed3438bb6bfa0c702fd29fb4b3a436ab592e3a4de3de8839c99c7e17b8faaeabc552208566daa6406b25ad58d8597cf5ebd4a5e36b2129f715306dd5bae147cce6da9649a1c7323b3e44bc195bf0d824fe6e262551b71065d2e23322b6b1d040f0f1fc0a7c28aa6925a1a8b43e2c236dc8d425d00877cc3737c5db5caca15c64abb012b4593c0e1c340f34a9815cf44078baf44732c}
\pessHexLine{1b5be67c1304f54a6830195e7238968b2f7090dbba3141b0e68de4a91270790a53f86ab3120757303f91dae22d9c9e05412e0a5706c202679cc2f6cd4fb0fdfe9708c2253ebbbb296080111647a7b300baa7a4d5729d14525917dc6a58c3ec094c607bf31b14f8b0bdfe8392aea344d58b09cc601905812d45dd88ca956469ddeadcc0e5a8f2155c7695f16e4d2357109678a58cd71e6b81b9608a50a0ab37f9}
\pessHexLine{7ae9eab9eba03e5d1fc3e480de4f67906e30a64e2d971ab66fff2cd7319462fbf62f1a0bbb6555a2627e5549b582324a261863dad45858e25dc9d7024adc6444e4aadcfc0a8f7c6ea82bb1e0fd1c5c35ce397278067da0522fb84d9460ee99726111083181419671688dd40b28d711a66a4421b520b04f59ecc2308619a10aa63c8ef829c315e0d47fff464e21a37cfa5a637ecbec79cd56f5b9cbeee021a401}
\pessHexLine{18873e8a7cb4af3ec7e9ccb4591603e5413eb2acaeaab30e96c76e598f03424d6ba29c11f1fc109e174e26854c45637c338c7c2d805ba86a6ce364fbed3f31204040b42d57a0f1be5a757cc700135490934a34ae66cd552b0c05732020a8974e2a26e3d883747bf3fb04cea52de1c47321d41f1d4555ea84b3e39b0f6177335def981e9634b4bdfe0690197e77895b3a72540bcb131c7d84847a769109635e36}
\pessHexLine{35124524c23d41b1a3e4f6fa3b587ad580c31243d8d33679b15bace36b57215c4e1d007ce752c07b4af8e9072eebc12069c69bfc609f6647f54c7183c6c415de2b14f062886ad700b77b28df25c9f7564e38d8831b496719b3b8acf845279e4e3be20277cd307ccf64c517a2171579c5de47c21e4314c1c22d78308fede8d02b49e6de8df661f8b020c05db3b6d73f82b38a186471cb280029a0072d16ca889d}
\pessHexLine{625d38d11ee68bb3be1c313374e9a24ee4879d8cb1f3546abcb91d867b168e0695d30dcbb8417293bdf5c6e986508e1e8cfe80cfd06fe83503613f06c4b6f71a12abb298cddb99ff8544770cc073481b1a767349fea86fba3472515a671db9c8642ea25efde40f5efd3a8aa22e23316cd41aaa8f5cd9c38a09a877ab1e3bfaed3be63ea0d4c88e1b4a371870b44222c64da16ea5a5a3769086bc8b1c5720f4ca}
\pessHexLine{39c08ef443bcb3277d73eebd9deee863f847f550775e8ba6266f66d1e848715097bb5639ced55a6d608e83314af1e746e46d269e5bfc7840af23f8a31d6e5778aabb0d1d1e9d188c3bdaefe99e18c89ff16944cb9e7ed05550eb446e15a3b4d480a5ad2e6a95df19eac6d15eb2ae3e7399d8b0ef6db56fbafb46708d721a5b477dd8cc077515e9d79cc37cfbe6879e06780c61927898d71d4b7d00b5945114da}
\pessHexLine{c55ecbe9ff2cfa3e56da2f907531e336516bdf19666a7c002c3ca977272ab6c45f0a3c0ebb2584ef69994279bb9ea1adba874e7083aef51ef6313448f47ef5d8e4e99d67cfd8836a8d16f000ca811d968e85651a0c69b5b7ff755cae3bebc72238e4bf3cdcc1b01f8e475cc50f9ae4282e53126a20747ed7a7ec7f504b0304140000000800000021004806976651080000bd1500001d000000486973746f7269}
\pessHexLine{63616c2f4269727468646179547269616c2e6c65616ead584b6f1bc911bef357544e1a3214650bd98bbc5a44861438c26e2c400a64439007c39926a7a979b97b462372b340800481f71a20c829d81c0224be1bc83db9fb47e897e4abee9e072959d62e42406277757575753dbeaa669a4755220683a29a2632249916b92ae985d465ae64182493e7529571142c9fcbecf34ca761f008ae3329d460f0cb0b7153}
\pessHexLine{e45a5c92dba04558ca3c1b0c76b67f4607a4822cca538aa4a1066a4920d0546634cb9324af05264b9259240a817f5949b98aa4658c2225b41ee8202d12a12774160b08d2a592d38aa5513ea3d2d05ae15253a0a6b2543cd1d574016da8cc49967a80ad45122c7162985f0b15cc85d1a508a4da8e031dcb6c4ed3bcca221cb5bd33c88254e82208059d1c9d9e4e4e8242a8e6ee83410e754987f88ae8b99cbfc4}
\pessHexLine{62000b69bb7028322d606b3a5132152f20dc920e9239ac58c6e929df09070e06599e85795a5465304d4467bdeb404943f9f6e37b3a8321cf698fce9685187d4717bf925989217d7c7fd94dce30fe4d9e89b4289798b003b6e9a060b312c86b36ae3239cb554aa50caf4449c1ac140ac6e8d92eaf980453c3e36c0dd8395722a5458ee3fc34d09abc022a7d1dd45063489eb8c60cbadefee9cfd097ff9fa8bc18}
\pessHexLine{d2de80f0f1d806dfe4290ed7931a16f8add5e0eb602a12f2ce686f9fce86540c2756f4accaa8a4fdaf0862cbc953fced0e69df882a26883876ab61aa99c9ab1a6935a43811d8590f872c78bac4c63001950318638da8864d92255d608be11ff34d2688375c392c4564e7f6a4313da4fdd868d5693026e79189ae52bf5079e4f3cc90b528276995f858b9c4b6a028a083a33377986773456ac64a428842e092ff}
\pessHexLine{38c685614484cb92be7cf61529135d8ddbc01f499324891f8363dd77f33c8f3aef59bf7dcaa1d69d1f3f90c6f2ed1fff06ce98874fe8f6fb7f90c6d4860ef67e30a4c2fa83cf709b710d1909defeeef7047b99e36b7384365b1ef4a791f1f1c3c8b1fe3f02ebbe1851355d74c1cede023d3487fb9bf7a2115b639fd8b589f0f92b9ff9c8ec4ccc7d25e771e9f229d64ec0fe7d61ac479e9c35d680e732f29eee}
\pessHexLine{19138b440b7ad28b66feb0868d1473269cac11ac7698a697cf5c80341afb6bdb6d4c7502f22c772b36a06a379b2efd30d042530c8f59e5dcca7ffe6d3229a08bf8922acdf8e95c5b53fc699e7bbceb6ce59cdc43bf16dd0e806e87229411938fde9a798b769b8be70efdb860b43ea5881198a6a848614c41694011d9ce1528c9c32be8b94296b69922220b1140632e32804f480132f4cbcdbc0a20ae145c9d0e}
\pessHexLine{321281c286b55aa76bb83d4455310548c1d2c9f219e590a86a0975025202ba35456f3b0d0a941540b11265a5324d659d9ba22733c48acc5028f41a209b5bf906a8d7b3fadb942aba3249fa97efc8d322110c6c5d525b38210fdf940e5d6e2639c5d2d4c42ebd53017d38c3bf242f3501394a725e007393f896e0f659124f9cd4f870633fcef8793379b33beab17288240d38c83104f7b3ad4b16098677d4deaa}
\pessHexLine{1e62fe4f17748f6186cc58ba33a7f04773222dc6ccfefddf81a86ca5cfcae27399f79e037ad79a56d11cc6de33e636d5210c5484ba6eadfc66d7a25967df9ddde1c8f3ae465eb5c308c55e1cb6cc4ea88db7d6a12f0bd31579e7f4dfbfd239d0c28b44981ba4751c077dbe73305c09de7f6ec8bfcecabedc536e851a90a6d5d845376c401a784b2bb369050c6563ad26bbc6102c9069fb6ed4a83a577955acc5}
\pessHexLine{1ea5fd283c68ddbfea5586eec88cb395f9ad93d6ad3d46a41bf3d9536a924363de46a62890a6e54f91cbd4c51d6a2f3e5cc41d4a6d8a455f856ebc68b24bf76dfa23d5b831d456bc252e37893746b5654fb5db777fa057f47a4c2e186af03817be322e6be9cb86fedad05f1951af5bb7be724e7ddd36753d3478b3bbe3ed3e19790f25b8490aa7d563eab641a62b1bb8438ee935425bd49d4472c5dd2021f294}
\pessHexLine{ef8da8f55c96d856f6e97092ab2354d37693dbe6f3961940fe5c96195e1d278c647c5b9743d119fa7fdd665423cd0d768750a7cb8b1688f8f3f90cb9b7ff48901447bcd275b93d6c7068d1031c8b271620dcf64363c44f3b046c71702de8059a13d3be04d9d2e70aef43334d451782bdaac0a06f711ea0eec09af1b311162b51e389c3c9764f7c1cb299bccd855f803e4413e5b97e67e70b6713d3e3e838af09}
\pessHexLine{9bed964308f86264b618066880d096d7a603126f7d1ef29fae83823b206e83a927e747c7ec3e6263a6f0866d6ed675ee9b5d75018fb94251de138275137c5dc89938797cd8a1ae949ba1f65808f6d7ccebc17619f2cdcfaa746822a07d49a079ab4dbbdb347d0d4c719a62e177cde14e7deb765d85212ec07eeb950f140ed70a5a2e71cdcfcfbda60fdffb4c8eb746dc1a7759fe696bfe144bb672eda5b6ac49}
\pessHexLine{b71a9b6ef58dbad55975cb3c487b479fa94aacf7e758123725956e6a1e9d17f1b8b1d4e5a069e2d119a31db5b6e988666a991a473deeb96adf0197c653a6ae383f31241c1b48d8848d76797167198da95047e9f4e58cfde25deded1f0fdb6785f5e9022f3a7892d78fb94559dc6d911e94eaa768632192644f68bdc5c17107f18eed7b08f2e2bac77decdacbe33507383c6241163c3a0e4ab8ddb6f1cc1f7113}
\pessHexLine{983750c46f1df842f5844fef766d4dbf763c6a3a34a6f4cfde1068dbbf4989d70262f08177225fdcd36f9b0791ef3a0797637c04bf0efca9fb218aaf6e6250720c367d80071770fbd72e98ae0a79cd20109bc541aff6494a00efa668b6ad529fd90d122731e688321bbcc54466fc139b34b9cdf9144f1bc95da2992cec7471c0b0a98c85d4585b23f548e681d83e4f2d46c1509caf86924fcb00b177fbc3bf56}
\pessHexLine{e37875fbc37bb692ed7127529f82cd97b3992f6ef08ad21324e17d5bfdb13f8e33318e8513b00125be559bafe253bc1ab43eb6e722a2369fb9f1aa133818882ce2bffb7e4bfc1f504b030414000000080000002100a9244da06b0500008d0f00001d000000486973746f726963616c2f436f6e637265746544656e73652e6c65616ecd57cd6edc3610beeb29a6a74ace5a8e17ee65531788dd062e1a048b24f0}
\pessHexLine{c5b0055ae2ae084ba44252b6b7a7d4088af65ab8c7dcfa0ebdf701f210fb249d2125edcafbd3a44881ee6945713e7e33f3cd7024ca4a690b27c258a545ca8af858c95473cbbfe5d2f02355cbcc046265d74b6e4456f367ac14c5cc6d0d82bddd2fe0a90496da9a1590d1225c0a6df38ccdc06a818b37c2e620ac017ba3c0087ecda152aa3003a85896093905ab8283bffe1c5ee460999e728baf98cc70573193}
\pessHexLine{aa240c75cd75ce590613a51dd62591e4192082e6c67013c3ee5e2059c94dc5520ee3ef5ebdeabb15a88a4be896446a85924ccfa0e7168cc5b5b24fd314411dc8582b358997b68f59c5f551eba28f989030d6a2e427cce44190f109305d1a086fb898e6c87604cf318c307ff77b04613ebf7b8b2bfe21c37fcfd0dcad3eda8f60fef36fee5500f80baf592168cbfc97b72006190898fffa47871b5b76c541c4b8}
\pessHexLine{2b8a0b2ea7366fec2c37962f0c2f59c164cab3d7b8bcd69a8888e8502ac91b04f1805804a34328c962bd7dbb986955f5405b27e85f434b44249c5df85e82cd512f1ac9e55e2712259293ee342f18857c80a9c675264148cba75ca3c8262215d64904cd0392552739c3caaa405692bf41410a2bb801534fd082c7f04281ac4beed40c39e66a0029298b4d39281d345af2da0261fca1556d63788d342bad2ed9a5}
\pessHexLine{40d019bd14122d0ddf5d5229864b12ad80bcb2ca92f85d58be445064ec5334c07d19473162b558549c9ab828689689dacb181f95e62592f3624d5c5d256d00b6c8aa64b72f1d0e7cb887ab4e653946187d1c016d4205b5c9ea6966a314d7c81031b6891042f2463cb0e8c87d3691e6e8e5081e7ffde19e5e36ba1891efae4c5cf24c930313c529d319ec42b8f242942481b0a2daff81cfba17dea439cc4bcbcc}
\pessHexLine{ef7ec2230e1e3fde09c34631cf95e9c09a10748fa62e63237ee48bd48ce6efde473bc38b0749b818eeb873f0a42142f7df3a1baac28ba177edcaad5cd04eec9b98b01165ca4363341e30befb5f31fe70dffcc59ee2000a6ee188facba4c68a83c36f2074fdb3d5b99376065e855d0f8927d821c6a81987b1bf17ee9387fb8f42aaec8f71d0b188a2bd306c02e80813dbd6ad52dca21edd2d162eb81dd1e1fe5e}
\pessHexLine{9cc1152aaf9602efa5f239bb81b0d733a3060856ccddd548065728b29219d3df99373bf3783f8a9ddfd82b1fca160b7c55b2683274bdfa7216f8c81ed3d33fc5b3d97be25ac67b67f16f94d2c09c2e603e36196899331c0df262eddde35bc04aebf28e822af994b5087603c2968675e89ebaa8018e29650567d45d9b1d09190d5e301b974226fc4d52f0097629642ba2f3ee64b6e1e4f098729eb2ca89ccd5c3}
\pessHexLine{81ab5c77eea2749718a4b96bd961788085b785fa9231c126ce58dfc0992dce9f40559b3c4999b14f404f8a9627cbb7f26c32ffaa2d91b54ce9b093959eb0e4803f29cb68c90592b827aca28b2f594c09ad10163685dc9eac47eb668d36911be9f89c325012afdc5e663da573a80dcda278e74ef5533d85a52de4c6829f2937f1432dbbb82c69bbc7c00bdcd05aff18dad89ee1b3d72e77ec9845cb66432bf716}
\pessHexLine{315faad7c44f2f9f3aa4f5e3d69cb3b9ced70e7510622976d2e3b7f85100ae4020a4c221042c9bc42199b21b1244d469b69003b475be7a0e992b449fb3e30135b1c1c9b97be3e09352654ede7ebf8fc6c6225cdbfff7bce6c7fea6dfd9beebe5d23c002ed5a77bdbcb782941d409ffd3ec7c524e828725618b4113e1d3b61616414565d585252ffaa368ef467123e731d050d6ce622770809701719078412638}
\pessHexLine{7d7b463eaf67a7d4a294c131fd1aa76acf89d157a0cb22ee5b2688df0578bfe225ef9bd2c1214e34b0848cca68782f26b536559f01eb8eb05631865fb510fb7d8816c0872e08b08ad77d95fe0d504b0304140000000800000021005c64b806b0040000e40b000023000000486973746f726963616c2f436f6e637265746544656e7365426f756e64732e6c65616ead56cd6ee33610beeb29a6374a49b489b728}
\pessHexLine{16dee690c4bbe8615118896f8bc4a045da222291aa4845714f45b128da5b2f3d167b29d0f6b5fc249da17e2cc76eba451b18a13d9cf9e687331fa9f2c2940ebe52d69952253c8baf8c4e4ae9e444254e19cdcb7510bc38f90cde3c16994a9483c2646b6d72c533c88cb5d282d2e05209496b09ae362745a972090b55ba54f03508991821cb3898a1a2d112e463818b7604b3e4097a075339ab84f45895ad7023}
\pessHexLine{3179514a6b310e28398603cac2e84ec470f222d03c97b6e08984e99b9b9b6ddc525b1998426ae844538ac5c27e66702dd16325dff25c656b98aa07e32e92043d7acc6969cc321e1642c825d44ab8149886098c61f3e19710c6e770767a7a1ab1b3a39711d34767613409bdeea24aeea5bbe2c59efe516bf145d4e0e17618b1d61cedbd391782d27f87656e0072fe78cd85aaec00eae5c8236d61ee46d1d62f0a}
\pessHexLine{a2d15d6fe761536ed32de620a8578d7b0498dc8d8200cff0813b7f20a6943958ec0f395f2887962988de3200fc636513186e84b155df4ad8fcf41ba44767b0f9f177600641ca1b0238a081be176b44296b78bff9e167f89a3baf302f4c8d418ecfd3f016b7e523360a6c3efed1ef63381e889124498db15e860de84de3383c86c3ca423d7881cc96a4b6f9f867107479527de60b536901acb660a8daef70429a}
\pessHexLine{74998041d9584a751098496de34cea954bc3a61ee61e37163ce33a916226d11cb1c4b9c6b627338dbbbd099aebae909974704525c9f9bd84c6bf007463ee1b6036196f3efc1abeb88aa771c24b817db3155d37225f5ad61f3406dc283036baebbd8e29032fef4fe079e7b47b41bbdd61f750dd91b64a975e6970e6871453fe80cd604975d05903cd4e8763a92e7c46ba6996d4c667b12bb9b6cd61da2a49fc69}
\pessHexLine{e20aa90e3bc3051a5e3e311c7d8a61511a5161af8d61502e0f349811d61d40b42d7b574700cc28f15fe010c64574f977f6befba844384ba245987bbb7903efc7c47e739c57d99c5b6b1204c4fa5cdebe6e278432a34d4c8c9652ad5287c6ec893c93cb0362acf622dc16024b70fa651fe9a0591a5ff3dc8879c2b1b9df2ae45de7b570f66c8ccc0d5731757b5eb8f5b4032c3bc0ebff0678dd37d0a8417caeb1}
\pessHexLine{f1ceb2caa907e5e86c9294eb95fc1773346fa98938830a452b5e4df9714b22b4a8e572f3fd77c0681fbd61e1ca1063eb696b9b17b32952d324225edeed8be1b81eec8eb6b5acca0b8eb7285e59ef3b9be361431c77c7db8449bfe8cb2d5eab4aafe0501f300c28ecfa3edc72617b05fd231deedd4cff2731b274d2086d957bf640f184c4e8b575d2fbefefa37d060be3369b1bba06a2a773d9cedaf0d2ddcd8c}
\pessHexLine{2c586f7264fabc76e8b3a65fbb4f0faab653cdfb697d903c87c9b538334f8cf86ed2822ef28136bad855f78350134dd654efee253060235e14d82d2ce1c55c69fc1495ebe9b6030a1b66f4fa955e9a4c346f1d2f58611cabb2f365b927f8c3b41d7e1ac73a8a77e61b7fe7b93288ba8d62362843af7a20aaa2f6842d3ce6e0d1438814093e0928105a1a4e640bff32c54727ce2aaa0fc8e1737a54d5117b45ff}
\pessHexLine{101387757bde61340bf7a69758a227fd3960799a97598d57c50cb505993cd33e9e6228366c40a4f2122735d8e7feb62483267ddd55219038a107dec27f01504b030414000000080000002100571b1d13f8040000d80b000024000000486973746f726963616c2f436f6e637265746544656e736553616d706c65732e6c65616ea5564b6fdc3610beeb574c4fa5fc90bd8b9e9cba805d3748d1a458c439180862}
\pessHexLine{812b7157c44aa44c525eef9e822208d25b51b8c72297026dff8c7fc4fe92ce508f7dc67df9622d39f3cdcc372fcaa2d4c6c133699d3632e179f4b55689114e5c08654520ebfb17dc65b91c4617dcf1e87beea2cb1be382e0e8f033385320eeca5c26d281544e8c8501cb8b321790e84a391869031c4aa30b69450ab99ea2c410af52d00a523122d5287895b50a9515b6834ae5adb4120539ca73b53471537123}
\pessHexLine{c068ed22383c0a142f842d792260f0cde5e54614ba140aba23993804e466062f859569259ef242e63318c85bedce924458eb4106083e8a56c407bc14e65c1a97a57c061efa5c2a1818598867dc664180d134c15b600a2ec0f0545616b2c50f6fe1e11e4e60f1ee97104e4e03805c385055210c47eaf108fac77b8ca7a941fbcf35fab0d4dfeb5fab708ff5f798daef8561a39c0a859caa569de137b0fe35d9da}
\pessHexLine{7bb80f813ddc5ff7c330b2942b58da3a5a55dc875e10b84c68238ac6f57858a563c47f240096f9efe32fc9ce0982d71e4dc88f36fe6ded4eee8ce4be38c6783f11f0c9e2ddafa18ffabaefe366ca1f51f4d77d8f73068b1f7f0336f1e724d5847e420ed6fae8e3e2c3efdb920ff7cd27b9319c35745efd971c14a4b49bf846c27a893609ff8ca58cdf0a28ad67d8eb53cb11425c6a1b15a50196bbd89b1dce00}
\pessHexLine{cfa4c33671b370f377d882e51ac1ae3c1176cf3bc0089350aa3cc6268b6d95242851da30ca45ab666fea46455d648bb4274860d1f106802323e92e196237b4127aa9a7319653fd6fe4c8893a77fe2f86538f66db3c80916abc7a4f90710b467e2258fd0fc1e23a02cf4a2e3e87a28bb57699cd97c54a9f05a2cdc38d48e63e15759091335cd91a75db5836eff013ad6e055a753a3682e79fb6c4aeda3a5b2fc0}
\pessHexLine{7913afb8e3092640a771c2ad6bfc9ea3a9d692568244370dc6bed7c941efdc8e9e6f01dc543f0e60e4387b1441dcac05f27fda76a56a528b8b055e5fbd79026565331fff9336ff660aafc5cd01e581ce290b078bf73f0165835bab9337c01d71b343166bcddf62e078eb0986c5c73f50f8008f161fffa4a57508b46cb4c2999fe2e2337258f9119f1f4a651d57b844d04e5594740ad2e2fa4a903e3992b8bf9a}
\pessHexLine{ee12c1ea22c34983923846010d56c870bbd6bc259e8f71b9baaca8579bcb10b2d6935e2958db97b4e894102912ab9b089c14e680e277b2deb433c0d15dd2de0174d8611032b17e0fb6a33c69b65d9cd29a8abba5341594711a2dcf51ab2d5b9a3c05bf7b590fa2d5398f3d31c622f4c309abb851c711a1c62e0b7d3219cd87a7348c4808730d8bf73f37fab73c9774bdf8f016e401068c18ad0f91e313013242}
\pessHexLine{99b0050446952437343ad71a834e582796b0439e53d2d257780cbbd0c945199e2a2c830661757fb1265978401b835a55aab242921aa8106bcba470086ceb42161ce961253d1dbe13b3eea25659dd8de754fea30aeb094ebf02c64dd1c1d4933f859aac26381946a39cbb0186b67bbfaea7a2fb89751b5939172bf95c5dbfbd23d6a30eeeedb30c9f2cbe81ff06c9b770181e31d6ec57dfd0445433ac7198dc21}
\pessHexLine{fb46d2305c86784e31d42fcb194c90e74a497c0c16cff914d86abd846137f537d51d8192c204292db02bd725b346328b7a61e4e9fb566d650f69db4e10aaf4c36e22f951972dd96d9f40ff9a63c83ccf75db6ef460fb745dcbfa5ad7e19aa9fbadad85ba199a8aa09a6d4b1503a6088240e0b4d8f1e2fd0b504b030414000000080000002100cd69f33306050000eb0c000022000000486973746f726963616c}
\pessHexLine{2f436f6e637265746544696374696f6e6172792e6c65616e8d57cd8edb3610beeb29a6374951bcbbe9a208f253a04e1aeca12916cede82ad404b94494412b92465c70972eba179809e7309d0f6097aefa3ec937438946cd96b27f1616d51f37d9cf9e6875cd968651c5c48eb949105ab27cf545b18eef8a5910db791bc6330e356961d7fc11a59af9fa925376cc1a3e8e4fe7730554e80f640d04ad516585b42}
\pessHexLine{d1395555162a658081e1ac864235da706b7989cfc406a52c9c542d33eb49742510cfca125f3b6616dc81d5ace0209805fe9615ae5ec3f97fff3ef84d006f9d91dc6620db926b8e7f5a07aa0227786459a36bd92e90447372055701e11dba405eda09dc3f895a86bf6883cb9f5fbdda08f07ce351a490197685814bb954eea7a2c03060471262b9344a55931145c4e673c3976058293b0bb180121ec1edef7f26}
\pessHexLine{f0e82988492194b2284354f20a50466e5ea1d87cdfd0c77c3290e0ab28c24096cc711f9b32bc81b9eadad2c2fb0dee0372f89fe5edc7cf024922c0cfe993d11edef4f68fbf46b490c2fefb8f9f6973b42302faedd7d2f80b30f279be4684604b0e33fff82b737db4b956082b87b75374f28e5f3da0944bb28e47e89ae76ea5707915b69a0d4435aef4b8a6ab738ff54aa2cb098cbc4d067b2107f3dae503c276}
\pessHexLine{45d16336c417635adc3e7c556e8715622bd081dd38ee9df56aed85375f836af882795f4a8bcd06afb7165960bd06e6204503aa7db8fdf4f734c31033c4b658dfcc48ec3ad562e5bd1632bbb8befdf44f140de5a07d99e65414c76b225e6d4a8c924ba0674c938b2bf2fcec877495decdcdb7e6f6b8720fd3153ad057ad2893c983c98301f5729cfe1e69795d112a3d94cf2011a592e7aaca47db19b910b81f79}
\pessHexLine{0c5008d62ef886e86444938e0ada871e1f887d6c447cfb99b8c85e5efbcaa17eb6bc506de9058d83a2cf472d7d76efecf4f434a55d9234fe3e8df7b69a58f98e27e9f3c0d5b037e8f6ca02eafb087ec1b91c98e2cd98d8a67665518676e1bc4eea0d2ece59cdda8297571c61c8513e6d55cb87b45f3283a3d07163a1e7ef135ce30816fe6943d82f52d27794f0ab53bfba1b44ff86fa727790fa8a7012077521}
\pessHexLine{dd1a09710bdb3514f3a63f0d4d86a315a6e68ec9d637869867f386bdcd72ec01f27e28ab816aae49b6d327e4a3986f4ae63d2940355d66c1cf550657fe7b9bbd90bc91871914b88c36e7be888288fed19f7e30cb823ef4300d55826a37daadc9e8856c2d7793612d2f1456371eb6139c02f1b08ac1273bd0d9b7437db0014ca75df00c7fb19aa4cec2f26c773938bad243fa87b1b4cabe90b7ebc718a5954e2e}
\pessHexLine{f18108aeb6045d5ba9badccaf8388cbcd0864c5f6e0cf7283aadb9d9d4a0ff483ced1568d01a6e40dff4abc7060cc471dce0089c814ebc301abfce26ceb016cf91824bba1ba0bcc96038859b607873c090c44cc65b0a716ca89d83afc2deb69f34e7693c4ba7094d14aa163fd585e88dee0c7281839cdee161621cf5ab6faa3719de94acf34d4c058cb51abaa15751982dc83f575d8b7a090d4f7f845d35c411}
\pessHexLine{3508ef734ba5df551526d85faab009f3c04d79dcc9cb3603f1f8bcc139b44a862d0e0e7f9a790852baab99bf2a1d9039701d3b3e68768e3a32818b1ebc5f76bbe9c8fbd1be3f7ca7fdb41d53a67168e1645230531ec918b999791fdf71a3e8c23146f9647ed81ecb789515b927ffea4d6db8689d3d1cdfb4c2a170f8a8487b0fe3e0c018157ce9e3d9078797db2bdb76acceb33cbb3836528b439d37ca687c67}
\pessHexLine{64277b29f7e9eed3f2b52b68eebba6880e9db7c57514e13f00472ff1ff03504b030414000000080000002100e20dec48a2060000cd0e00001e000000486973746f726963616c2f436f6e63726574655072696d65732e6c65616e9557dd6ee3c615bed7539c5e85b465aead04bd58ac0bac7f021748b6861ca04016093122479aa9480e35435a568202051a14ce6581e432c84503b405fa147d803e849ea4df99}
\pessHexLine{2129c9b15314b02d9173fecf77be39d6656d6c4337da35c6ea4c14c9adbe37cddb2c93cebd2deb42cf37231d846eafefee925bab4b79239cfa042acf9fdc69792f47a35727bfa2b794992ab3b29134d7d63527350bd15c94bad824c492ba5a50a3ac69170a9f9d1ce51b91eb8c66a6adf29198997be90f6f445942e1c4d54a5a494e7f853f6d8d30a523597923de85a3b9b1b4363627f65e35da54c9e8339880}
\pessHexLine{29eb046706c7b5b0a2c4b925ed68d58adc8a066e75e5bd5959c87b513534d30d15b25a34ca2574f26a5441c9d5229321f3cb2e475f013732b5ace8b01ab45755ba15b5b417da362a179bf074874216f28ec3923618b892959317bafbf2b658a03f8d2aa7f20f32e36cbceb5b6bcc3cb9d2fe8db09bd1289773aa8d29289ad26bda7ef37d8c8f8f354c34fc44afcf69fbe33f1c07958778699a701dc7fbefd2ca}
\pessHexLine{e46d4de9f6c77f8e462885b1b2a412bfb05aefecd6dbc747ef6c4adbbf7c87c76f7f9a7c19ccd1f6f1ef540750b05328a7075e936467995b260add6c0ea2de3efe69cfc378cfd8bcad1086a2f3df50147158882a4e4abc8a93c9ce6c652a59d6b0fa7567f58f14298bafa76fa6ece05d7f1e051731db9e6d46444aa0676ac9cfef44e3134a6be3e0c292b210900f226bb892937117c024f6a77835db0098652d}
\pessHexLine{a8758c3136509b755ab089756af542351441289799cea50f6712c3dbd84b728e69b33628fd41f533a93d645fc86557f76f7fa2c9d17448c5cc1a011421aee5582d61b24f4a3e60825d2a57a96bb32c35f3b492e957d21a8a9ec9394e2af9c15019ef70e97d4d7b7b4593b20eb781b333a55c88181a764def911ce7ce8ebee098f86caffda66e0be141fd427653efeac3a390e351dfaf241318f03ed30210f72d}
\pessHexLine{0b52dd9b4b7e73a0d067911958be3c1faa7e09b269b8c41172f358381889400094f6eaa88d0fd03b0813e6cd0f458bba973d0cd3ccc8d4812f7d890670a2b6f13ee4e80cb9fe02f442ec6d03c97fff8b9647d1e5f1597cbc3c3e0badff7239148440640dfa79e3bf7bbd42977c7cc0e287d93348a56504a60b897a7af31c58b0125ad74721980ca66f3aa77b28489d2ce6bb5aa9ac3f2fdb8227217cccb96191}
\pessHexLine{5366ed93bea47ddc644a5488a06ffdf2e8122f2bcc8060220c4c07338d0695671d775c0dec714e67a7a7a747d1d9f1809aab780739d7cee7d0c2c5f03ce4a29d259f76307600a3e3292cfae00ea240102fe0d357e2e69942044ab862940e83005440a5ade6a6c80f1cec17814c556ce8fdcd177b3421ea5457f8a9db26c5bde5e86b45f990e193b40eeba7924c19e324e531a2e1cc76358c1460c0091f522417}
\pessHexLine{6ca7466f803f2fb987412fd8251d04396fc61790062ac9f7a4e8d49b50419d474c37fa3e641d98649f469ea051b983a129e46e669eafe302cbc9c2f2a6724261d7d1322787aba83801ba588c665654192f15662666dadf516bae3c64c2a641dc63f4c31fc160aeb97f6e946b0704db85cc13f27b07b78acd14b2c4fe02ee9ff382e3cde33a14366c3878c8961c8502519c6003f1701835d23563b2588a5a0719}
\pessHexLine{a3b17b882aa7b592d0b25eb55b84f27e795ab4bc6d60b1c98cb5581afcea320c80df35728ad68e3c9131130468442b74f2a207cafb77f273be1456a1e2915ae164859187e6f1b171711288117aeac28fcf451c240be6d719437573fde0379fc84aa7f356fe5e32e2f1bc7a7dbe8aa9b7140372bdb2d250bee86eb3ffcb4867c03095ce4481facafc33948f90697eceb4cba1f248e4b0be7643fc6124f8cef077}
\pessHexLine{da7032c07b38bfe5f330e3fdbbdff2ab81d3a33db0f33da1f278505efb75e89032e0cbb5657f6d05b9eb0ecdfa5ede3124af1f24589ff7d8d03b8a780d4ac37a474fbac1abd124f8a4ff5931d4595d0c7e1bab45e163d40fa89c7f1a5cfdaef6ec147dfea9c90936e0e6635ed8afac58a32cd1474c186b98bc4e4cdb8083fa10820188fbfddedf3f9f0495ddf2c7bcdb1b18c2591893f73b1fef1dfff91ba5e6}
\pessHexLine{e7918c9f8d030ebb00b68f7fa687cd98c41cdb7e58b429401f43f4b3305432c1efd9b903c140cd2fb3f738cd6f85b69d5e5f552ec34320a868f27afbcd0ff1ab0f3d6eb78f7f25358ec0c8b5ccc3dede15d7e7f4eb8fe2642dc336e8fda8f8609579198481edea70573da1d680b6ce447a004a550f8b6be4492eed482e1503f985d49800a29721ea01b3026608238e41c5a8a9301cc322fda4abbfb4b09f250d}
\pessHexLine{4810f5ec375c55033f3e5818dcbba891711a437e24417ccffde3f55f504b0304140000000800000021007a0d2c62fd060000b112000020000000486973746f726963616c2f436f7272656374696f6e4163636573732e6c65616e9d58cd6ee34612beeb292aa7501e0e1379032ca08db2187b3270806433d80910600c4120c596d81e8acde96eda9691c322bb0826b73d6cce418000499e20f73c8a9e245f75f3}
\pessHexLine{5791ecc9da96457677fd747d555f352937a5d2962ea4b14acb659c47e74a6bb1b45215ff8c8b57a3d17b8fdfa12f3241f1d256719e6f69a936a5cc454a364e724139440d895bcc63d26265a985596a9988f431ae645a0932725d8874b46c751b8a8b94a4a5655c9011fa1a06f21c2af55a58aac50cadb4da389d26dee05fb55ac95bd2eac644a32f326968a3d22a6751a32094c7163212ee580da3580767abc2}
\pessHexLine{92554e89bd513c532c637681b0d89a881ebf372aa0dd94f152d0f38f5fbce885e0c972298c19a9521474ceaa64b17e5259b589adea469eca351b6d6e3f2e962ac5773b7026ed933495565e0baf8aad3cd74aada2a7d2d989f5b637f84961c55a681a4241ddda2f954e6bafcc125f299dc9f5e7a5d0704b9bd1089b555a6c1012c6422002c1054d69f79f1fc714dc185295458005863e057a18ff0ee3b7a67f3f}
\pessHexLine{22fc04d7712ed37a387aa63430da7dfd3505abaaa0846e9dceef68f611ddeebefd31819252abb58e3767d8796ada5bbaa0ceea784cb7664c536761f7e6df64681b92897251ac6d36bb69ae30f7136d9be15ab83f2738ced83be467ecfc8c922d94ca22ad5ca0d8e65a14884a2eef180f2cba9136c39aafa89039fc763e74024d5c8e487572485b835473e1f99b4f7eda7dfff3e53cc49f5ee5cd67f7fd2fb5dc}
\pessHexLine{d2e53c29e467d618a6be9ace48bb3c13315759e729ffa80423055b33e136cc4c986d43440296380250be7022fbebe10cd032b3cb392f7378fa502ec4ebc59dd06a2157ab685352665a512db8301692aeb9226d3b9ec528d72c81be6bc03e6185ec6a27e7b715980c15783d7b1f68fd8cef09f021b511eb78ec36cb3e7d854f2bf7dbaf8350ae50d6623addba6042d448b877996de7cd4d4c97750ecca9328c15}
\pessHexLine{c2b6d64ff49a82f7a7d3df7e1d938fcc310b4c13ffaf81c99e8116e29b3ec407013e0eef9f03f7303e43744ef7d0398a8dff3e3d82510fa77e0c23ce9ce9949dede267e6ecf6fd500c949479651e52327948c946160f6b391d6819a562d5b41ca6c5011da69edc70651bea745f1ccfa025a94793292f3ab1f488d2519c245a5cfbae54993fea2c1b9d7b3ac627a5f325f58de42845f7e5b5006b81fd82c61a84}
\pessHexLine{ca8e81ffe8639f8247a3eb584bd7bf1f3676f90ff11230ef599afbf02548d783b19aa1ade7e85e98f5bbead9613fb98b1f9e1b4713001c0435329843997418bcfc4cedef7adcb5bc8dd824422f3437cc9e5f195fa68482a0362e7d77833b5c9d2b0e8d6b7c19dfdfa128de508a6e2f8b4e0c6a86cda8e9654b656c7f2710fff607787ef9f2b3cf9f229e53b634a7dd37ff6b5adf3b7415d2d58741e2f47721e0}
\pessHexLine{0d8f2323ef846b74a9600e7a8e6e1e6b46fce072ba9a19142e054d5bbc8b26f89c8edbc6d8914b1c2635a53c9385113642d416481cee83ae07dc0d9667d827c8a81609dce2d85aa1416251346689c075149eb1aad15952ccd1f47cb46d4537b17965b8dbdc2f9bb06c4dc22042ec39f40911fa9ca919d985d254251f6317f5b9d1a3df47c287c2450a99c0fb618f6c973656d9385ff840ffa9bcb9c2d533ae81}
\pessHexLine{e318f6cf3a6f9952e15b27d39b9f6a327ccb2421d4e5fd6992a3e652779c3a509cf5bc3e5c872c34a8da7a79e2941f70a8490ff11a0a9359e9bd3fc34a78a03b12c12105ad6f51ab3b77b55a9fadd56d742eb4952b89cd345248da2414af7dab60117f3e3c8f7c94524773578324773d3acc5e896d9de783c50b538aa593f0e95c1f8c91d27d47dca84b6d38eb72db8d406a99c5c55aec9fa31743f1a43e3537}
\pessHexLine{d4ce4af8b04cb1ad2d4293bea1cb7ac1c20bcc07f3878e1099a8f7d43d102ceadf56ceef2be3c466629221c90f93a31c9490dca31b9cc2bb1cf26e660218ccdd6d5c96783a0c6a80e1b92cf0b9f24f371e363c1438e2a7aea90f30697d7cd7c5fda19a873f6dbd1b57ed0c884661b467bbe428ab20104c3f5aac6421d89300c11c8707d952f3fc210a83ad435ce9d6332eef46136c6b1cba3ddfa7609f3135b6}
\pessHexLine{338628ab380dffbef0c1f111e770fbf80df3170574d5d15df30ccfd15395c6432e70e73ab9e0d89e9e746787212ff9e6785feb3e755c39f9e0e4e2a44f0d381e7d30187874d172d7eecdbf5c87472f7c882c9cf9a664ce4191515530f05fe2a8cab778a6d73808c6396056b72fac280d2591f7748c2be739b21a98c35ee3ed5f4f2e1efda5cd5d976467cc47d27eeae9f9f011e6be40f52aa12a562a4f6b326d}
\pessHexLine{6ba3d9043fd90bedb6d2567563d7978e3fcab6eb6bc0a2e6491b4ac3fa3af4af59dceb084eed586ffdb54faeb8442695e1b3aa7055177112a0e5adbc1977e81fb6fd9b30d33571b8773dbd6c39181148a7ce5b55e4db3a2377dffc97cebaa4f46af9f501238e07e90c493e68199cd82351a4475ec5fc0e504b0304140000000800000021007b85dfecb40500006b0d000021000000486973746f726963616c2f}
\pessHexLine{436f7272656374696f6e436972637569742e6c65616e9557cd6edb4610bef329a6b984b4652675530448eb16966c2308d224b5531488a1104b72252d42eed2bb4b2942905b11b4b7a240d1632e01da3e41efed9be8493ab34b5294220789119bbbcbd9f9fde61b469495d216ee0b639516192be2139159a124d3cbe33cd7dc9840789927a71717f150c81f95ce4f78a672ae375e3d6569c1e9e5f73593b62ecf}
\pessHexLine{b951b5ceb809825b079fc1d3198754905ea8b49a6a56c24469b0786cc454f21c32a53577c6e1e449ec2e185672c858656b8d025a2d4c60b89e73e0738e8ad03d91d71c98ccc1d415f912c363592cbd5acbb43dc0bf968390556d219b3139e52686835b8144d5a66219f7de8f3ae323a1b35ad840555cc2faf89cc917bded718691193ca8a515727a2a3121f8ec0e4ec45458e3956c260db61305cdf3b8ac0a31}
\pessHexLine{c122b8143487a382b34d975a6939755a5ef820faa7ad7830675a903108170694817bf0100b0dab9f7e8f20ac70eb56978ff833ae1584a5caeba23680c255340e829c4f20e3daa25398fd306f2f84d6adde45f868e31daa97f1a827ebc2076fb68a02c09f30c4824cb9a5d31c7a3a9e7da7f22deb787c8497566fff42ccb46ae8d6000c2fb00409bf820492d5dbbf095e070e2d2dae080e1d682c25c000d30482}
\pessHexLine{9c6306732e2da889c3c80bbe849453e1ae6aaed175870d7ca3342fc1cc98f691e7377bc1db9b9def2e302a2b845b8e4670b4ebc54dbc4dc1819e14416748d625d7ac303b931c8aee6c464b015fc3e1f385c8edec7dabad4fa831e5daec704ba063b983e213cd2b1fe00e2174315da2aa020b36a2dd1a093dc94620258151ec728d473336a766b70fd902fd4d0909a9b3dba2e5b8b6aa6456c9b8961a1beb4cab}
\pessHexLine{122cd7251244e1fc47b8a4eae585e515de8d3d9c225c1107e0c3f5b6f3d249ffe0b4504f9d0929cc0ceb98d6a2c813cd274262f94397aea442bf53cca32305934c84a56d6b7897c9c699c6705835294b0a2ea798ff51d43b2311a7134f9d85733ec57ec39627efda4d1b9ea3249798a81710561891e1d0010d5f75b54c77d50e0f51d220138322e6bb6ca4074d01065b17b0af55893e5ed3f5d8241d2a7d8c49}
\pessHexLine{d3cbae900f7dd8dbfd8d6e1dee2d4cec6fecab76d5a1a8961355601b795604d00bb86cc140cccaf548191ba37f758699ec2c8ddbd8d6d2cd58899b6e1fa2c241b31ef849e2b877e0878d5f13edc525ab12fc1d9cd5d251789ca9b24a90e4c8882af994f519f3fd460c0a850312a4b29ea16f0c6fc0d137b0d53bef499d3829470543cf558f25d21186a869189a0ad90c5b411f202d31a2ef1c1a6810412d90e1}
\pessHexLine{71ce79e8781ac3a987e208f180484fd596469b6bb28c496433776f52b0a92342dab8b41f64332570522c042a68f9cf63436fb09ee6cc55c0c02bed93f01a5e3dc0d5d365c5f75ec325f698c5253c18c3250e359153c64eaf681fa23b288912a061f5e637b70a4fa298cefffbc36f3d750da3662cccf1c2859bd2e199a681df09c0216a7910ad79b6c450b9d3e7f2494a438e70cf9bfb6eddbd8f608ec86cfaed}
\pessHexLine{436261850c50fb82352298a3bab0a757b5986fd8733a1debf0973c436f0c8d2148d65c4e8364996408e75efe3e2d2f4dbcc4acf7a98576f69613718c7b8e05339b5959fdf20e6f8577f7eeefdf8960f5f39f4e5a73cb900ef373acbadebe4266c2f00bbcf179b4171eeef579018fd65a24e669ce4fe788d75d566fdfbe8d7a7c684e551316ae9f372e7d19ed1feee94e21cb482135f24e751fa9ada51a377c66}
\pessHexLine{e9265f0da386d03fc4549b7cd7f4f4c78c406f9228b2f51ff99cc6c811dca554eeb017eddf218d2109275e7814c548099266f6d211e4eacdaf18c8f82b9a06516746f7cdb49f396d458f108bf7fc8747b2fd6e842af26e501009bbe1481f59e11a47498a449b6f627ecbaf99194703f83619b87ff40906f0ef3feed516c2f02b6d30d363dfbd7e987990ed2acd75b8c3983c7ac9743af6c6280ed64cbc190ebb}
\pessHexLine{47ccc62ccf13668ccac6501bfaa6eb2315677fb19438fa68cef782fb04756b9c5eab0cbf2eaffbffc4ff504b0304140000000800000021004119cb3d85090000cb1c00001e000000486973746f726963616c2f436f7272656374696f6e52616e6b2e6c65616ecd59dd6edcc615bedfa738b928424a146da9010a48de0096ac42459358880b04b0b02086e4ec2e259243cf902b514981222d02a75745d1229741}
\pessHexLine{0b036d9fa0f7cd9bec93f49cf9e172ffa485dd8bc2f09ae4cc9cdf6fcef9669c159590355c64aa16324b581ebec8923a132593ed5742a66a90991997e7af5e8567a229ebac9c7cc9ca1b2ecf84aa078327071fc17329597b10b3e486a7207110589270a5a016900829b916a9e036aba7c0ef5852e72da4508af29e4b01712e929b4122505f56b29aab109e83423d398742a44dde2848a63cb9418153de930892}
\pessHexLine{ab2c6d38b03205d554646938f80dcee16cc2257e1a8fb33b90e25601931cd4147f53885b60790e3593135e3b19aa2f0475a0a768c7c19341c90aae2a96701703a79da23010152fc1c5e579538b82d562f1e54536c96ad5bd9e9789401f27dd87d3ac7e9ea6599dcdb811453a2ea510e35e227a1f7f55d61c3d33735582ffa4709a4d5e565ca25ea90683948f31769392a75a377817700cf33fbcf3c163fae9af}
\pessHexLine{3efef319261cbc532172f8e907337c3c842baf960d0f0e0f2ef6981f7863962b7cdba7b791161c6764cf7b0b5e08aaa4984856f485608e4453632eb81363455edab9c7c301c0ad0a0b5681d777f1c287fd7db7d80cf70dbdf0bba09c092dfd153ec2fcbb3f9306f806428dc2e1a7f0945e2a821bbe1cd24b9195e6ed48cbe0943f0cb9a79c8d240a8d6fdd3b79ae5d3676764ad1c0567fa109612dbe60b8772a}
\pessHexLine{99cd10ef846a217961f316cd588e98de145fadd7a83cc66000543902f3d7bc5d0908309c6b8c3d25fc1d99716d89f27d18eac500177b3597053050b00f5e86411a9a60a0452586832300e050fb13b7b826610a378a8267279fa2b14505574e6cd0d31f38ab82850901291ae9851271bfee7b9cd50f391ee3938ded8ae34ba95e75fc1062136cf419bd251763e39cc78eb50eede2d35517e39e8b3d059b3c1b6d}
\pessHexLine{cde30d99b704f03eb0d73034a50f2acc7939a9a7c35bf7e43cce71aa7678f31620814b90331e6faa27a189f3add26977254f7521c8cab431f515a74c7889b525cfeea96c99128e53be8132cb695f88b8661916e2714ec60faf462485bcb2d647fc4d44888ab2f138c4684ed5890dabf527d86e61604d1b698509751046266553d4ac63e2f068adead9a575b01af5d9ef7a790cca2d0598b2198729d98b021502}
\pessHexLine{a9d5ab1834d47b70a56f272653564ef8fbecb518d3b26fa5bc5f0623bb5ade9abde6ca43301d39ebd600bb43441fdc8834ff31f0ae143c6f4a1fdaddc1bb5ca049e04a75b41b56f11cbb2d4f5f3505a5be3d762de511a4b60f23b5dd01a9ed2a527bb63c06c9f62148b6cb906cb740b25d8764bb1592bb56c107d0b8534afa78ec4af64360ec07edc442ce41add28c7103d4361181477aae36607b0d5d01a823}
\pessHexLine{0b5b50eae8c9052c8ce9428a2c115a03cf15b21c2648897b4bd0e600676eaab14d391679daf12027d95a303001d6e8bccfaaaf104b11ab90f3a51bca54a8daa2f0033d5935859d4819b128716e45f8677fe9cde4b3575b6eec408472835e25b0dfdad1c2f44dbee3684ac691d04d9946c44f90089648a6bfc68fa6bbff169383ec0e9e3e2b30c633a81d12be4ef090d04d49f031d153a6f435a5479336cf2b74}
\pessHexLine{59d89bed2730fffe6fe0deebfd14ae5e7ffef245f7a51af948fcfe02c93085f9db7f903a5a50bb69959e36ead101dca3c85d1324d7f8f69f7f63c9a9911f99adadb7eb3dcd455e1e7e2ed2f337a11847e90cd3843f51d1e491cc26d3dae987cab74b6d6afaa6fbf0332830255ecf7cf30d8bc6fdc0ed3a524582599a461c8f4711eeb07194f3711d3c3064f727cdd02358ecd0d2bcd678aa84a2234856b7be7e}
\pessHexLine{d747b488a6e17ec68295f8c1fb2d4cfdd1c2f8a5024c09d0315e5d63e6ea8f30fff19f383b5804979c2377702a6228ff78a3d2222cf9c768cf6219c543e761b12e31f998faf31fff65122b4d66adcea9f9ee2cf1d66dd0428636572469a1067755877cbbb3a95066e9ff4799d395e297027b653efff65bf0c64d8925fbce6c35ea5477f3efdfc57e57064ff1b09aaa2d5571b52cbe07895c47c74e44522f5ba8}
\pessHexLine{71c1dc4c033e900818148428a1dfbb19887eebdfd0fcb7b7ffcd04c0e12dd443846e5b286c03c76af50e0e4f96fa6cca13d39eb67106ff7fcc9fb7d9b8a0bddacca3ed666e64dbfe62d3d87e19c584bcb52d71dceba7a4c8c17f03f6ec9d53e71625bd0b858d84b592f5494b9f268b824fd8603063326371ae3b976d4a575ff0d7745a463a38787270002f4b77f3d4b50d34e244df3675d74caa89157f834d90}
\pessHexLine{2ec1f48d14c4026da4abad2967295d570de82e8acfb86c7b775821d0cd96be5eab25761ea9188965a9bd166355ddd0f5165d77e99b2bbab1d0775f5e6aaea1dcf58cf9bd24f20885efeb4deb6ea4e8560f335b5459ce8977d03b78747a47369053871c16b4e96371f7aae6950223dbdeb168b2f7b83e8f9af997e216bca33d6ce33ffd6027769f688ec439afb1e642d7e82f25afe806ef14b7afbd0fcab96555}
\pessHexLine{aac643ccf99b269be190bdba92847c2ce8c69c20098f02fa3dbc52232aef0bb869b371dfef60f9ba55d669bbd2d311b741090f416247af8cdd64b69d255789a05e65252da65b72b6293711d6bbaac1b371e7454de88c1067a29109df25eba6992c197c642acc277b48ee3f33bbca0ced15c81d3fd1bfab43c4a48ca8f9dbdfc1224001d0fbb5d92d814e55ac53f570c06c29f496bc6e4a027e07c8051e3b1cc6}
\pessHexLine{a195814f5a641c2226b0485c3baf7eb1e6d4fecf1f607a9add5d6cdb1bd1ad90373b6d8ceeb864072253ad3433bad0a33d0ce8f73227e64d854b945824ae2e46c6225377a95d4b0c2b56ae25c32c6cd2088b0bd2766d5f04d7eb55d596a24897920fe2219523e87e570b3dafa323fb8748b891015ac2ae73b0e02a1fc664bcee94608f6e082e2a09d0d3de0db88d30c472899d812e700bb46cc1688a3ea3e996}
\pessHexLine{e1f9e771b82eb175e353d79dec2163b753e2e673081e56ec7e98bffdfd47701dc0f533b42b54d93dd7c2b1ad62cb759551db7c3d54d8b3b6f0327d3ed3b872273f57fc82f9777f820e442808ff5e9bffea20fce9ed60582cca5aa1b5fda41f131e0cbdee3949b408933d756a4999cd8669f34a6fa175f4e02ed14a3a13487d571c4ec55da88789add121d547ca26bb15a4097b290d5a6a3e0bcaa6e0324bf00c}
\pessHexLine{1c190382de3d44d4fdd1c6768e9f91d6f5532c267fd8b758fb5099c390e60d16123b41c0c7fcd399a2c30fca498f870e5628529b42905ce247eac4ea5a56ab279fd3742ac7211e6fcef07c44ecd63d52c8bc2db9dbed6e637f61ab3d8a6f91a6cfb26bb501d7548d9a9a831b26fa0ced9dfff1ef034783cff4dd4688740709dbb97e19d025c8a6ff89fb2f504b030414000000080000002100d85ec2c2eb0400}
\pessHexLine{000d0a00001f000000486973746f726963616c2f44656e736552657065746974696f6e2e6c65616e8556c16edc3610bdef574c4f9592b56ca737c76e61270eb6680e46ec9b61089444ad584ba4225276364581a00882e4d616eeb1488116680bf42bfa01fe88fd92be21a58dbd4e5b1b862572e6cdcce3cca354d39aced14c59673a958b3a796474de49271f4b6de5b168da5ada89ba6376a42e8cdbcf7369ed}
\pessHexLine{3e6c54b9984c36373ea17d2ad50b59506bea85368d1235e9bec96447a6a4b293b6aa17847fd251c111c875b0b164fbb2544023a3c95572624523496927e77055da3aa17399d0b1336dabf49caa900a1c72d93984672f12b9eb1111f9f79de62c84ea12dad89c68c0d956e4928e0e8f8f6f173931add474245ad91da8ce558558d0336955d1cb27a251c8f746b1e45d0e940e0ffbf51c59b8aa792a2ed7569ec9}
\pessHexLine{af65ee94d1037e673291a91a79ab1cf15d676a2caa46ce84ad7c5a303165f258792fd18151d4643ad9a0a0560a973602097c33a31d3a59b4f2deb774fa0414e191666714d54861873891594c9139c7cb8c966f7ee4d02d56322c2c5fff84a78a1fb776b37842f8892ae5f0bebd19653bcbd73fc7b47cf71b012cf1e1cc798ccde881dfdafccc6fda3e7011e5a26d65112a651758c3f45e16c3678fb205f06b9c}
\pessHexLine{74c96f2bc4a8ec3555b4f739fdfd17ec2bcea2121792b4d15ace393504b9e5930e5be9682a9fc3acdcdbdeb891273b78e3dc70d736528f398d5e55f629d7b2e56bd9cd428e245fa06dd2c614692eac83d1ca9c0da2425da4b54c55592ebf7bc51071d2b4e83f379a353822c03ef0d470f53bccf2bd687ba30c7c8e5410b5bdad7c9487dd259dcae7670f6b859346bba0efd168a7d5d988da9a4b762c85aafb4e}
\pessHexLine{a678955d9a995e17234f9ee8d11c35674a4bcf415f73c2fccf94037358285dc83402d4c8e74d2486ca2ba1e772edb4976f7fa06afa1f679d5c4a35af1c45d66068fd797279c239d9b42eb57d93f2ce3420a443496783d9f2cdf720022f7a8d0be4391dca3a6371d9a0fdba2627b25a6eb63c3848d7b0664cc9069d9a92003d3c2c4ef10c81955e3b4b02650759c239b04e28ddf68eac7a29a794d5263f875274}
\pessHexLine{900827bb014450cd8c53601c500a3885844629e715651c4d6f80aa829a45810acb8388491fe78d3ba71385ea2d5d5f7d18c3ceb3bd43bc0fa607dfa4967aeeaa61380bec63ca03c8fdedd84f74f0bf10b5e2ede5db57a4a60529608c09244e9ca3ce0436f1084811e7a0d63c425e433427ad931f303351b3ee162758a68f41737e2ade431fc9514c7c815bbbd757bc1908c30256fd7878e62d0d5071928baea0}
\pessHexLine{0d8aee6ca8467027b62cbd5fc9c56a23b860a87c385697033f27d014c59a1289ae59c17866a9a0c0d4509c8a93b216ee08a5ad30bc780c5d44b7cf61f58a3e4eb865c693f4d8d7572b0cafbf183f6eb413bed582d285ac0e386cb83f1704498d7aad4ad3f97b23ba79be90ce75377f45b2e179bc0a16e42e2829d8fd1587b51663f0af92ed38f1f57fa9efd00fabbb0cc3e5c12a8e17c9edad2dc8d9fd0a17d5}
\pessHexLine{5363ff972068df50cc0ae69061fe554142e77cf48a394427feeebbb19a1eae0bcdf2dd2f5b7e1ef81a59c96c61f1b9e2358415061d08595cbeffe3e61d9afadf08e2df1a0ba9b8506e11d317e93410aa5f32798f6a98fa8f9d6ce12f6c1cbbbf9ac30169c346301d94113ad7faafa4000e1413c7cbf77f8e0a3df3140c1f1e412ed2b58ea335a1180462ecdf30bd4317f39c0de38508c8009209d547969aeb9b}
\pessHexLine{4d6edc3683d2f24d86bfb38984a47de43be81f504b0304140000000800000021006a3bd2acbb070000ac13000021000000486973746f726963616c2f44696374696f6e617279416464726573732e6c65616ea558dd6e1bc715bee7539c5c14da75a94da5ab423653588e0317701221325a2082b218ee0eb94b2f775633b314c920570d02fbae17ed7550c040db27e87d1f454fd2efccec9f48dab251c0b266e7}
\pessHexLine{e7fc7ee7cc37ca9795d2965ee4c62a9d27a2889e29ad656273553e4d1269cc68f4f9f167f44c952ba90d6649cd48909656e4a54ca9105359505e5ac5b3a27ccdeb369324125b8b82924edcc88a6921c734557599e2e474e3f619b19464755d2682779195c662415832b2c049e3763935111d7f3e2ab1df54229174f1fcf232fa3277c285de3c4d53cdf6aa4a96d44fff59e9d450efd5776ce3ae9374212aa92f}
\pessHexLine{f295b22f5993190878a6e0b9984b7ae58d94a9dfe215b111175aa9d9c092c1e41f4b2be75243615ddabc9c3f2f1395e2f76894ca19cdf229d6825b43cad019bd4416e8eee7bf8714549462c28fb51bbd0be96c32220a52b544e8e9d644852ce736c34ed58ec36896179665ceea92b634f902098050af614b776fff419aaebefffadb2fa1e38ca55e87a351a5f3151ce3482b2d9724d94a19e7e5827e44fc5bd3}
\pessHexLine{2ef379f913fdb8a64d3b73ae54f1130519be5b1326b6b505c6c25c24efac119892a1f5a41d5bda847c6e029fdffc130b903a012a702c132b00883f1355cef5533da780f54556bc969da69032d96e9e1ed89c6a551ddc9c71b003132d05d6e1d333d813b6d19c7447bc39d8b1acba931c8bc07ec249bacaae71da0d55596ce8aaf17fdc39141772668f60d5fe94bd261482f88000767247c070ca0b98f69ecfe1}
\pessHexLine{c057c0314315e85c701560a175a64b01714d6b45392d48de3ca6441869f0f5e4f117cd78e1c66c572c8a82ae5a11d79db2e9615d0c9ac8aa6f60988fd3a7698278b94677a1bb5fff057fa2023ec79c1031cea6fdd7f4eed77f8f462da2a779199b7c2b1f2ab6ab6fe4f712c6044b95d6456db872aaf01a30e62de9dddb77b73da20695e9b13e7575c9f259a40e23a772826a74857e6f29113aeda29d14c2186e}
\pessHexLine{bf18171275e556ee4b6b962e79694f5e1bf3bacc6f6a78b98565975c5e776ffef2192dc6b47872eeade15a4b2523e842cb4a6854e2392d2646a10d076d6d6ea315ae8293e6f7693880854f2d4f7c959746a216e432f65d270244b75105f8496dfd6e9fa9007b6070ecee87de6ac4547b15944527211fcfa2d3c6cf2a4f5e0ffc80326a3c806aa43e685cdd86915c2397264a32a58c1cbf6f2136954ca2138645}
\pessHexLine{e3054f0c54ec45257036400e2c7c38401e021f547eda6a6eda44afbb91d7f6d0db612709387c71252c425c1a8a228e94d7e6ea9d57ad6ab3515130480c9291d6c9def4a17c859c8293103f5d53cd17c30a3ecfdb0a7671e92181be6b708327a010eefbbfff694a7a4bdb237ae1e61a91f2c679e4228f1899cd721959c0c2c0cbbe7df3e595df4f3a6eb2bdfce41cb4905e84ad082ff6280c872a5d0c07375a10}
\pessHexLine{34a1dd76e7da89236f112afbdbcab9cc498ff890bc69657a445fd653bba924920c74e3aa4fdd0828660487f7a3903727d594391363773bcef04f8fe111e0c8f6596545117b0f772ba43dcf5581789ef916e0c41c4aa9768d91e543b6477b6f379f3a1a7360bde91d5ee17a33e4daf2c0c75c6e5eda71135636158bb99ff4b6875e01f766415797e3f36baa0df88d439b8b10f7b9d8a59682e73775be8ad46c07}
\pessHexLine{49c059e823bf4f451cf18b4d3de536dd32a28c87bf7b5261b86860c2634babfb0df942e74bf942982c0233ccd35a3ae686c8a2d1548867ac67058e1dafc2c982ee7ef91bce3343b2c70bd794eef3a4fbec2463c51f27df097332a0a5af1a5155b8cd9b4cf83aca44099e19048323bf69d487fec60c719bb8457740dfd215186624715bc5f22656b3b8405271a556cae408708eb276df2efb316fc3956a218273}
\pessHexLine{185e3b290dc1418e5671016e8452d39979eca4dffdf2d76cc1dbf8e3b0bbac389fcd7853eb0022ea0279288ca10b743cda6d1b5db9649d51a2c1521621ff8ed190fd849ddde5dfbf41fe1f0ed0d0d91e7a0729816d113844e6417a1034300b3b9a5028913ec0ef9b62eee9fdc7427cf80c0843ea81c889edd8d1b0f3b0c375395345dad00d36cfa70db57ce268181ad2e32135ddeb47e3ae7eaff921794caff0}
\pessHexLine{1e48007d34f0b47f30991ac59083ea09169fe07509feefdf73fc9eccf10a145a8bcdf15424af653aaa4ba612b0093b6b5d72eac520cdfefd888f1661fe113947c7c1c55256b5754fc9161fbc91df78789ec6add64318d979f8602645ac6e1bdcb8d4bc9f3faeb16dbd77bf338c58e8a65dd949f58378eb51d6ece70934b3376ff0024f64e51edd6cc59a1ec216053d4806402b8a3f89a26eb1b1e6579bc3d62d}
\pessHexLine{05a73fa48f4e7fe825b448e79bca0a3d978ee11f10d1ed9aee13ddc09f6c8ac3ed9c36d4f5ed3bfafda3db477b7a99d4ba8d60bb543be74d95492dd9ebb19bddbad90ff9eff7e1ddd1a81b3721d8a11d536cc14b6f870d32133cededf8d8abc7ff8943a697f5922350bb7ba893b1b7ec3ae86f87a53c69c2ccac1e8ad04af106607b3c5f5dbb059836785ca75dbdb67759538f1dd51c00c7934ddc766174eae8}
\pessHexLine{ab96b3bcf42461b7ad0e9a47c5cc25a605bf8d1b92e5958cff107bc6d093a17a9cd563cf88ea57628e81fb7f7d34ce36f801081a8ed4fecd29462ae0ab2cadff8b51872af2e58852434dc18605ecee18b7b8750ebef725120322d9d6790b86d8b18eca0b8a29f68160e3c27bf6e7e32c1f3039286aa8fff0a1da3bd96e6fbd857fadb31c1959a6effbc3d6ff00504b030414000000080000002100031a05afc4}
\pessHexLine{0700002c15000022000000486973746f726963616c2f44696374696f6e617279436f7665726167652e6c65616ecd585f6fe3c6117fd7a7983c8554659e2fc843cf3907a8db1409605c05df3dddf540acc895b81792cb7249c9725b204882e0f298a07d2cf212a0ed27e87b3f8a3f497f334b52942dfbdc1468eb3b48e4eeccecfcfdcdac4c51d9baa14f8d6b6c6d1295472feab64c54a3d373b5d0b99b4c1e1d}
\pessHexLine{bd47f3da149a549952ceaba4d6ba562bed68696b52b434973a2553566d13d12ff29c1a2fc4d8d291aa35e9b5ca5b163ab125359926a720af1aa40e4b8daa571a425e64c611fe57d694cdc638de59e49a12eb4f8ee8e8d1a40487ab54a269fec9f3e7d1af4cc227aa7afbcb8e6a622b5d924bf095d29959fda6c2320c757e83b9e6b5b5cb11eb68f1b3b2d12b5dd35c816d6ed6b6f12ea15b2e4af5925492e8ca}
\pessHexLine{2bf9fb9774422fb6959efe91828dc3cb39fc4bd75fff39a4e0b27f3db336c77b8a77de9910fe822bbcfdda944e37f4129b8905e109bda4eb6fbe07d58f586a849e9faa8e93828c1f8f9f5678dcd079bf7c720a993924356a85171fc44f95cba25a3b93b65ad4a70aff2020d771bdcc3b8e8aad75cc1414ca7dee68e3a25c97ab260ba3c67a0541aa73b3326c71907bcf041c67cde474496928923bcb72abd25e}
\pessHexLine{6eb06c4b6ae9f463512d703ad709dcf9bc2d98b30dc3b0a3bff2a4eb81b4391297ac41e2c55e767a4549662dd204876eba63a244d5299d4f26c82e5beb820a5dc4ff7f610ade786184f51311ff86aedfbe1d27947727bc2107353e602ce2fa9b3f090754ba7efb155cca8caeca346a0e1cb307c5fc4000e894de8410f6d75efa01374f4942746f8274dc43b87fa23a21bbe4db1f0781443f9f6ea6779fec23bf}
\pessHexLine{53ff562e3d4c8f5db2f9f3e5d473ae8ac516929d292a7ab50bd3ac2f8759a6d57a3bf33531f32531eb343305702996cf7e89d3d22f94b6896dfd7a32296d99d802702ae16778c94cf3df4bd83188e0eb2f83c98b6d9c288702ef53196bfffc0743c667787fa65feadac28720bffee16f591595fafdeb1ffe2e2ae84b95341e4bcf4cdd64a9da46cb5aff8e82fd35a781ccc187c7c7c7d30d947940150814400b}
\pessHexLine{7fc2f16482beb2063c535ff7f05d0c8f967af53f72e1b1640f87f0b60d42d8b9b72d97364f9990d3abcac1f0f4a38fd15e6b10ffe14e17f6c6c5034d07e6e8dd47c875bb500b03615b52bca520ecc993278f1e1f1f3f26ee94e8e06d69d0ca8bae252f6b5bd05c3ab302ee569aec72c221d9a0c9a71abd33d565431de8f7bc854ddbdcc2eb3845e4701b47efbf8421094c29db42cb8c31c9b69545701c1abcc7}
\pessHexLine{132713c06e6aa0a2cd1b033e2827caf0b6c83c5aaac2e45be20a37a562ab26fd04b1306c1e4301f4951584ab5165d26992d8bad6d2e829b58502e426aaa4058f205b38b9348d9e2436cf3b1abbd05b53aefc70d270bf878416762ff099ca04d267980c40b10c4071ad1b388705fc07c996f1760fba40e31dc851603fc7de42e56c58fa423bc9aa14444803fd13927597aa9e77bee3f5aab2dca242fa9cd03c7a}
\pessHexLine{d6bd7096d7ccf7f60b6431f79df98caa4890b513e4329e2d6f92482d7c303dd05182ec5c50e5bc77c285bc1ea464d75e75380f79b768a6bd10ce24d03e664009e6c2f1b3dbd4f0af6b8bc8992b1d8ac0cdd4d3f63d3940c59c000a435f364c8296fbddceae3bab3ba447e4650d75ce23d605bfdd52a4db5c28219e474b9337a801e95c1577aecdf4829e762329bbda8fa0912e75bddade9ebfc24ee0ca5a2f91}
\pessHexLine{7ecbc2b19a6186a76c9ef0eaa86bc695755181c8f6411f483702644f61526f46b79367aedbfa779c2cd329ff3d5368816dce0753b0d8a2db252605013fdb42af54b83baace6428cdd1269771f7e915e0300b1db7285b36b57a8fb272c7995d716b3a81f6a750552cf0d285a4ded02ba198b136fc1043e06bc64b1c29243db197f6098bf04e8f050efad8a370519f7380d5407b26e59a8a57a60102e833ec62f0}
\pessHexLine{d4c54dcff4ee555505a80398c31cdca4629c2bebc0d0a4f35e0c7b380f63c9431c339314f106f28432d0f199bb8c15ca07a7d12849a0277c1ee36b7fbe936e8c040d46538dcf5ea4135f03a20f9010e19e3af141b91c55d72e187f7a615e50bf1a531ceebcfbfed8bd1b917bc8af7c14071767403e271c9ef8ab36abcca70e671cbb160f83bc10ce3cbd193eefdd1acd613492ee5b959ddddcc25dea60bc8768}
\pessHexLine{b1bc90b28bc1340765748f5dbd0a2303ef3789cd19b285823d21e194ebc097ebc8d683868d8c0afa5aedcec9f5b211291c068cdf92a543250e76cffbd8ecd9b9e9ed642fb89b30e452b35cc62a4d63793525c3e0bcc32e2ed77e9ee68d183390d82cc87577d24841cb71109264aa5c6941461f96de11a79d7747b45ecfb65e231a68045d6f10c788130721379045f8e4378c5bf7405f86ccc813a284e7467f79}
\pessHexLine{f7bc08545a343cc7f0b48d829b6525c6ed912bb908c593be0647702825cd1d1ceba00a23c0ef683bb70cf70fc707df322f469aed23f147dd609a958701a2de99000b3c4ae412b5775c2bf646669f1929e638ce08c9ceac7a3d82d2b4569bd88fada34bc9ee47a63d10bfe174b80cf30966926eaee91c471845d85d7db4d5414cf367f497465b4297572322f8c935b3d2715141f3bef70c29b4e014d9813767cd}
\pessHexLine{bd13c73ed6df379df47df81e14e6a7ee86d1534971f618cde86fb8be18fe4777ad281a509a078461827a67f54854625c27f8b2d948dd4dfa0806d02e35eb180a5c7ff98540f60d72cc3461c829c5a30fae08b5c104fd0a31db50e04b6c0ca1e047e69bc6ac7193783dc1cde6ce1f13ff05504b0304140000000800000021007a39833b07060000d410000025000000486973746f726963616c2f44696374696f}
\pessHexLine{6e6172795365636f6e645072696d652e6c65616ead574b8bdb5614defb579c2e0a92eb5126d9c51917d23a6156a9212e0c0c53712d5d5917f48aaea478120aa19430e9aa2da4bb924d16ed2f68d7fd29fe253de73ea46bcfc4434842124b5747e7f19def3c24f2aaac1b3815b2296b11b12c988ba81165c1eacb6fcb8ed76ccd47a33b475fc0b26e8b8835a258439372903c2a8bf8a8aa45ce212af38a370255}
\pessHexLine{40869a80250daf21111b926650f3868982c7a344d4b239920d2a854a746513c0437c5a71d6f01858d4b42c0351347c8daf772c6b39e42de9cb6acee24b4859c761c579318a79c3237a6975a9dc7135c77d04011cdd19152ce7b2621187c5a3a74f9df89eaa101614c1a8ac780132c29f18be11ebef2a8c1cc39123b49438f149f03a98c2f6e7f73e78255ac693293c1685e48d39add4f3b73e4c6723002d1324}
\pessHexLine{222348bca42da085d9d7d07ee955537a61d6d92b7f3442e1b2e639c8360f3fca68527399e26107dbab37c6a88fe601bc852bfb961c5439437d57afa0c2ffaf6031812a5040e0e3b9f15fbfbd128d34b2ad92d5ba27e8d251eb07056b1eae249cc0bd1fe618b17e677bf5dba0d873e3e8cceb50f941c4ead887ed9bf716233a18a3f519261515a964f3672ea08795c10cc8f2ae9b2219a046811e6c624d017781}
\pessHexLine{6792c3716f14408abc8273c7cec4a0175052566599f18b91160bebe770ce9fd12d5d3962f87a4ec7585091d21aaa40c9bd70c7bdb9631980555576e99acb78883fe62916465d6278696b0ef68cf6bed11fbec172c2e453524f994c83a8ccb03691f9a1cabf0c09b2306b60019a105e3b9db598ff6e3aeb7ccd544e4cd5d4f2386cfff8176dfbbe2145ab6e828c9b0067f84f05a3b019b88cd5cf0b2ab9cfcbe2}
\pessHexLine{a22c785e359778be089e989bdbd8ad75cd616929e5a574797cb2f43f8eeaa638da788d0e4de1eef1f1f17897c694efe57861686e2ae3fefdfbc8be3ffd3bf48212f1bcc54e73a808f2c3343f81a5af2fb52e6da32752861ead98babf41f5525b3d5894b6f84e57181aaad2212d0fd4aaa52ef2b5a95921910ade7e0febcde82c5bdacd8170d780f6e5a2f934940b3a31a1a40df4b252b6acaa41ee307aa8e343}
\pessHexLine{050616a75425c188e53c0f358c017686d40feef93bd6c31b558665823f2be2ab55a495d8d310c21ee874653964d1569a87c43e610d161ae9ccdb8c2cd04f2dd6296a370920ecc0db51e263ce665aaf37a4d13730d6389cfbc0dd58c8986326e349a394201ff6e517961a4366189c5b054cca329ad83bea89934177d2e82e09ada42d4197920fe9d28222c50b2e1d6c55bf3218b2380eddfba24420e474b6f03f}
\pessHexLine{9eeaaae19705b2f71cd5a06717c01a6d9d3a78ca0adc292c7c5f853393154746b95b95d43cbc63559358a36e55ea6e1ce625798dfb8c1b11be87bcaac1f6b391ad250ff18f45178a24d9fef48af4fb24d873a64073d84f4c8b51b1ea547f424331ee96395fb3ded00b8acb76ae4f3777b2676c0f9bb4a01e267041134d4aabe7117c5f88a4ac73c444b651c4a54cdacc2ea07ae51b660c592e2512877738df71}
\pessHexLine{faeb653553dbe2482d9db81460a3df5d335911abd36b9b6c96418c0b2a3e46e5fda60971cd9eabedd24e395168317423e41bf486462dbc3c43ec9697151fff08e7731e8998ad32fee8199c5d205f7943ebb43305cf90be39560d9e9cc1f6f5ef4088ebc9a1cdee487ece91d8392677e6b33edc99d2378e4fad469192cc6c9419e5f404f4a453816df01d211f9b607450db5f5e83c5c28df654342ef36866deed}
\pessHexLine{fbfd8e01a3dabc6b96886b6e74ead6ee15bdbc33f677c4f7f700d8d026009bdb76816b8a7499f4566f5910fa58f742b508a995d6d1af1659db97351030c6b5e2d6baa458864ce3e5e1fdc20ebdbd8539cad0247d389acda3c25bfc86f236c41d356a3ec195930f39a21b536fc54be9c20185be15341663e28f5ab77c878563e3e6467fa42170c3bcc3218b8554f0b59e7cded05b425a6b34bd3690a29b61dfb5}
\pessHexLine{fb65668913cc704acb5862a83b5f9588baec97ac1bd70748cd47c5f6f5afee5374508da7d37e4ab6b43b5872f438fff78f0bc6cc50c5365cf4e6813bf7ae6d3a170fcc07c4f6dd5f0f8b3850abc68492874863f6f0d85671ba99a49bedbbbff1efcd2e6b8d1374f46298a70788be53d37da2dca140ddf8c0b7fcff504b0304140000000800000021008cdbae24c0070000f71500001f000000486973746f7269}
\pessHexLine{63616c2f44696374696f6e617279576f7264732e6c65616eb558cd6ee4c611becf53546ea4447125dd76d6b380e575a000863df01ace4190073d64cfb065924d77931ace38010cd83094a38d043e19068205623f41eef1316fa127c9d7ddfc9b1f6965c0c16a356277fd74557df5757144564855d2a5d0a554226269f84a44a5903953ebf7e42d576cc947a367277fa0f7641e295e72d26299f39822a914b7a2}
\pessHexLine{9a581e13d497226729cd8551a6952873ae35d7b4908a18419709288e1642e9f2a45022e394b2394f437a3faf32b872c6444e652234e9824762813399658ab98e949873ec715a885c947c94e2d4ce391685c2c9365c87f449c2d7144bca65490c27407c2c27be802dc1f39214346476c2a208e7a357d3904e9e8d7296715db088d3f4fdd7af0759f8b354b11ec982e77667aaa45c0cb6078b7fca4bbee48aa6ac}
\pessHexLine{e06a2a6e65f981090f2ef6536aede9081f315d88e54785095f2a3d1ac57c41052b4bae908b31dd7ff30fbafff6fbeef303c44c9efdfd1a85f047447fa1d3e094262fe9eaeafaba799e1d9fd915f79c1c9f3909afb39cd0a91f66ac202fdc7025693ca6fffcdbefa463a73f94f7b0e61fd0a1e3e32db9b895c9445ee95e08b6e9b060917672a3114a2915cfba1ccc529e2f4bb88782cb878f8f1d3b8dcc849230}
\pessHexLine{4aa4d49ce2a3f3cf203fa1f91a8e451e57b606105ff21cc94ec546e44b98044e131bb60d093147cc8036a6775ebc04a2b282ae5a5f2e99ba8a22981170f7d2c6d42a349686b6b6f503915c3702d6487c5024f890954d143323667f05855cd93fae5f90c2c1fb3c653c9b75c91826c933f0e9814263eb5ad3fddd1d0db30758fd9d7493c24982fd7fe17885e5053d79520ef54359d4368b0f6734681c3d9a593d}
\pessHexLine{cc6c2ed2b717c90846864be650eea4e76f3b0c72df9ec76ecb8c2f9961bf137ac5231973d0d81efbe14f3004380fd4385f0f9e0250de8d91418a6e595a71b048556a01335f9e06677f0d9051734854c8b092cbbf0e2c9f891c1a22b6deb4e527430b8a1b96e66d592fa44c7b4e3045b64f1f15f6585e27e3bafaea3ab8bab68043582d3154e371a503dbcde3f1c6e6ca6bbda02737ba6951c8b5ecb060a9e64e}
\pessHexLine{cdf4eda36aa5aa78afe99e8ca2658647351b2fadea2c9819d15ce6bc473e8bca8aa5b3582c165cf11cd4edd5540db3e39b861853dd82bb6afe689bc11be842b5e59149abb0d50bbbc293d8b8311e2165cd7581eccbdaa4d7077aa9deeea5aaefa42da4571d5e672c4de9aab7df423638743b85e68c412d95b9c502644f07cd215dfd9b26a9f77aae3ad073b65b5849c9b0c32288369a4409bbe57469a2843d64}
\pessHexLine{01fd6094184a6b824bfc466ebf1fa3df3fbe0e27bdad99ed43f2561d353aa6fcadb0d13c4563f3f87595116c55e3fb6fdee08a736d6e5676eb8f9b6947e71016b0bc0586fa001c1c650d8c05d6e9a09c2b6367b79ef5831cba8bac3dd3411fcb0eb7d67de5f750f3206e0e2367073bf563e8791c3f8f471080e9b32d7667f3b9e2b7186fc1cb70de73e9af3ff488b0f48ba11113acbb63653f8afc51e49a979d}
\pessHexLine{819dc9a494cdfeaf3ffcf79fe4654c7fae49f6ebd67224cd5087b2b517c4163a377834d67debf38d71d2016d139e0177436cb52636e1b9b5bda8d2f4d30ef6071dd4b4de867fe76717e9b545faf1217feb41c3d944cde6b2c255b69b2eaf49a35df6c388294c207f7b339cdc3c8c6e18dfa4dff5885a8112ac5ee0d266f5668592a6770c2c2d7cde7da40033ab91f256f6c2caeed56320669cee4ca1d706c7ef}
\pessHexLine{367b5677b871810d875899a76bba32835c56a533bc84c8e8ba8171bb98f2193e70e48b3e71ed3bd24cf1023c86b1c0bdfc3cbd725e4c0518c065db9155520fb96ca53b32f312a3bc6e771a0783ed02dba7ef14f8f3c6e19c8ad6a659b8b1a3a4798d2a4a364fb9a3b5b8ab70e7ca547ad7b8857c1f56dbdb5e0fd741cc08d3475c8909ad05c7b6c1969a53745ac996a6b653f38679c97412229522aeb87d1b83}
\pessHexLine{196b08e9578bd4eadcdf7d6d2ff13bbc7226a009134460573776f5ade104cde18de3bdbbc19fdcd831c26e3e14ddc94e3a68d3a83596fbc9020ddf0e13c62aba7cb21e081ebe9a8ef7cc4f1e3a49d772726eb048f73ffd8c9f2a48f053defff44b80510c1fae79f0ea31287f18627843726fda164b708671935ad7685b83553b3fb5ef184def5cb92ab4fd92549db9bab26ead5fd77ce0f5ce6d9585677ea8d7}
\pessHexLine{59361ade26fb53a2b95c606be4d0d2b2ab35bd2d15acfdceb7117b221cba1412b1a20011349465dfd41c63e1c0ca0af01ae73349363d6c255a2232224dac1da1b9509591bf0ccfc25231c3727570199ef78fc8c3392ae4b7a87cccf26e1615256b1fca6dd8fc0bc3d8bf1ba688aa7c21d3d85d789df80b8addcdbdc1db6d6abe3ec214d170e8def06649c616d0d07e973f8bd04d90e0a70c802543d03a912b7a}
\pessHexLine{7acbd1e4a1c90ef6ecb480e33987f061c331893f0f402401ffc2a4ad63f215e6d199f9ba2cffed04fe54fa969f6367ce5286e4c49f70174d3c312f498deeb41f4f9cbbc4ac4cc30f2192152548d543c9e1edee2bb0a201f734a022b4ccd998400ef1eeb32b626fecf3a3f658ddd56d5c7c6c6f8dfd2d670f779e3177767a7a7ae44ded357ebc277b843035706cbed0f3adafd59193ed46f0e7cf9fa3363ffacf}
\pessHexLine{60e9cc8a78f777dff5474c44f97fbf8f1ebc8c9eb9c302f730b310356e7491175539404473365417659cd97f2bfc9f124a849ab8b49b11b8905a94e256986a251fbbe01b7c277507c8ad910bbd4c26cf238e87835f67fe0f504b030414000000080000002100074a037216050000fe0d000026000000486973746f726963616c2f496e746567657243616e6469646174654c61796f75742e6c65616eb557cd6e}
\pessHexLine{dc3610beeb29a6a74af65a860df7e2620b188e8d16761a2376db4360089448ade852a44c72d75e04b915457a2dd0732e39b44fe0bb1fc54fd2212969b5fe8d9b06c9413b24bf99f966e623cdeb46690b3b9288b9e126fd415a3661fa676e782ed83ea9b998473c6c3ada3b3e4e770531861744ec2acd5e104bee5f0d275fb342cd98ee115e125b099ea7ee5c7ac88d4d8fd11c45eb6b5fc1aeaa1b5258c8b924}
\pessHexLine{7abe5628a5297e5a0682ccd5d49a1476c01444822ac1560c34a1fc124ace04352010cc00f3ce049f31189ce712ff179a11c3e50494e613b40bfca04ca7708250864f24a31d16d108ce0805250bf66d84beb806921b25a688362362cac2261705bb74415f303ea9308006d34720abfc1a65d220b81233e7686d3d92a46606b36481ad96ec5d2229a718e92f4aff1aa986496857bec7280497ecd8ea6961a7e8f2}
\pessHexLine{d6822b02dc57b3ce78c0facf23a6eba925962b199cb8c361f74f92974ad7de72a41545677bb250d4f175a7e00bcb0b660acd1b8778a289348d2f26c973cd6670e8aaf0b6866db8f9edaf771053fcdac752d470f3fb9fce96c0f618def2debcbe0e14f878f35d87e00bf43444ada4da3b9ff2d9abd22dc6de314d4097228a282bb1f8941758b22790c03524c4deec80237058d8a32597af899c3034e3b7b01854}
\pessHexLine{5c4eb1a960fc9d0b19c6b09944ae4f90a1ba7397b1f3a73ca207e8a3a308e3dda9725f0e1cc48106f493a4d87b3ee57c8e4705b35042dc11e802b7f386a505d1b46721f1fb6f61e0e18ae0b2b19a63f36ec3b1ff7889442222ee77ce33fc570d034852b3d856751895c0f3719f44e2279ad1c313ef3710685a533664b2215c5f70c35233cd8567be25db119c75c6344d92fe7cef533b9f0bb2ca65af21cc8557}
\pessHexLine{b7078f92a6c1b9f0a7dc28a4ec1c57b22e8caf21d63ee4ebab9b3f3e5e5f217195e830f6fa68d1f75d630f1e626a103d639736e365e95c481ca8c6a1b51f3a7c24e966e4ca6fb58233fc322892283908f3a6a573e4e16a56678195e1ef40e408858165a81f23ca0a4e19365de64dec7cb1d9e57f8a0e0a258d1712a5f1d7f555ebbb3af37d1884ece6c3df837acfebda59ce46d5d9cd877f46f93c04f9a63cc5}
\pessHexLine{9f01430710dcc5473871c1dea10dfbaed1283adace7b81a0ad7a289c71d9cf49deb6b35ccc49dca0ed48a0f2c7f64281c4d2c4ae6b4fc8049a76524baf630341eaf6421e662973adfc23b1a960d85c45011b09348072657a6d3df4f70cc4edd026705131ed8aeb2f946dd8d19acc3b81407310fd5b73fd1117f0d6996a223a49412cb71bc53d0007556a346bdc25f279b97bb2bbc0078ce62eb924a5bcc63bc8}
\pessHexLine{d1e159f292112e396cf53bca9eb66b9f485dc00be48c7b1d0b18a9bf26d30ddc84ade1f6a4567902474b1b36477ead264df075e61567790b9c252952ba939b64e4f36d970b65ecea372b8fa5bdbab5e2f10593135bad6eb9f6ec853abc2b329fc0ff5085b8ab681b449bb46f8147a5fd9e04c2dbe6b6e287e16bdd8c1e2a5fe6691b2daea1d33b29b79dfb05920ec8e37b52eaa6e53fe43248a03d90b5afb041}
\pessHexLine{06e4d919c47e78edcdfbf7964ccc3d39c5ddb32e0e920f247163e1d3e9667ca9b245f79203e27641f540de41e59f5dc856d249d34bba7fe3dce6c6cdc517a9ad5330bc1c616b632596ab1bc9ea569f96bf9771ecfcebc16b71b6d09e4fd6138f92aba9a41e27b0e0d3791ec4813beec90a83dfde9f9960c3979bbf31f18df2e0f88d37932430b1fc0e7c4c7192e51a2f0711ce9f02b170f039bde04a4f07a717}
\pessHexLine{f178ec155c56359b90286248e5c37f6bfc0b504b030414000000080000002100a4a4cdb0fb0b00009f27000028000000486973746f726963616c2f496e746567657243616e6469646174655265636f766572792e6c65616ee55acd8fdbc615bfebaf989c424634136d5d14d858299cac03a7955b2376db8321102372248ec42f9323efca694e2d02e7d6162d7a4c0f05da02bdf79efe27fb97f47d0cc9a156da}
\pessHexLine{55121408da1808c5f97adfeffde671755e95b5118f7563ca5ac7320b3f298c5aa9fa2359243a9146cde4aedc9ad1e8dd7b6f894f555cbe52b5280b2560f94a173213b96c36625997b9902257b2d9d62a11997ea5eec5655927b0c6285a148a47324e47896ae25a57404f380b9a58160d1c9ced844915ed77a733603014cf537770646ad843fc03b36229730dbb33bd3462db283a262eb7204e22b655636a2581}
\pessHexLine{c56c058c9b346f4271efdd512173d5543256e2e9a367cf6ec8feabb2de8cca4a15c2ce3c5632c974a19e997a1b1b90747fe2a3b21ffba56ef422531f335f76f0a7aafbf954d5f9d648a3cb8289e0665efd8b422fcb3aa791a7759900b147455c82dc2bf151269b064d75611509fb9f779ae866f9206bb19d2520eb7a87678ec00a4b019b369f14e2b387e25c3cdf55ea73f1e242c5203970fde8a5783817de15}
\pessHexLine{4c3df4e17f3330807828aebff883b8feed9fc4bfff8c8f9110bf162fe662fa81f0de0b263ebdefcecf770d0ee9a5d84dafd00e054f0b95350ad6e07f9932a216e7d396892bb16bec94578793f124a8c3b3311c3982fdc0716e17464da5e25358f6b2a6631b0418f1c92db1acf1c38998c233d4c9d5cf973074fde66f7b0bcec4f5977fc525992a56261d4f90dfc50e8ed2059a04140fb3e212fc89242f748672}
\pessHexLine{ab2b191b71fdd5dfeb6516642a82c7f557ffa01571094ebe0351854e612931b5d845b16c5423c05fcf516334faf5bf44a3f34abc608e8254cd07e31429eda4362a522f2388c8d4c031014acd7245483182708d705ca7e1842759229a9d5bb5776c9b5abfd2320b7e264d2893240211f0c1a7c311676282f2900b553ade88cf72601cdce173e1513238171feb42e4e42c1f9665e6f3480326f768c64745f248b8}
\pessHexLine{2df4ab70a9330379c55b6e0ba15187748ef6ad9f42705d40b6314869d3d19aa17d293be189de429bc692de38a4bd75cb8fcf3badef020b2376c3aa6c1c475c8b5988d92734256acaae4122b0065c3ad5700c6c09270f36e4dbac3e989985978a74b47ef01e7bfd5bcc14e8943604a906c5711888033374124d2e25478a07c722693a6dc273ef05b8e56c6cd96cf46b35fe1168aa02b361aa6ce305672314cab5}
\pessHexLine{4f32300e8c8182b41d43db1888a930967502eac5149cf87e173ce438e5f2e382edb4a1b087640c864bc4c60f5fc9ccf76d3875e39ac621d2343ddb00429dc2aacd9da4a7fb2460732a613a85ad9086756c9e94450987c152642b827f95cb9a1f36fdb2cad27edd12ee855afa362af024300c311c2c76146f6c1d264c698bf6ad948958de346c20fbaa64f63cc2c3c2027276255ec31edc2dc58b6e3dc4293c1e}
\pessHexLine{652a0f96c1eb39942a4cea697dd380e8f61115c2cf8ace800bcb78e118b082b1a7990469cc65290a509b67303fca95a8e0778a2fe6facd1b23570d8cb0359d48f51abd2a5442b56b01ca831c62fc30d1b92a1acc715d30f14e7ddab63ee976e1eb55b5aa64bbdce728b776f21c5cc0d3612d137d653d88d2b5cd5410141ac45966ba3ac2840d448fd21352f18721d4f92159f412043a40be3de424fe2c73b7b2}
\pessHexLine{a329cd2c33eb156d0e6fd513786e890b431039c828bf9117047d401fe725486c2dc814c0201dea6666da43988be012137e5f74d0b56ee71ab2d983f73f104e91e2ec4ca35ca4522c50c1012c14a2910234c3fc88832ff51500b4ef8b87f7e5e2808e7bd76602ccfaf97173acafbffccb19969dbb62600db69eee7965ae1bac676b00265f8abddcab9d047757e074a7226c317509158c6b56b9301204c5541730}
\pessHexLine{46e9125bae72ce6360dc7639e30396f904d2550d90b336bb6fe9ec0e84299751519a27e030a892017e411ed19deb4bf12219a020af49cb4bf1f53f0f1496635cfb0fee7213bae56490f3eb5a2d3311f9441b02dac2e94b12adf9fe78336760e2eac3f2eab8bd080b8123a06fadc9b74e70d860e0556bfa1da7b258a993b68b0722da03c0eb5b83697ad62260d77309393938e1a87543b899ae15a0767001d8b9}
\pessHexLine{0ed2758bb96cc4a99748ffae736c5c4dd7481400f4aa7e58afc4b3ed82fc0c4b41aaeda9e896d75ffc4ebd0cfa5ade1acc26d10026d3758bc19b2a0395615e4df056a35a81f120275b0ecf588bfe000ed203bc0366d4243a097d3315cbcb084896b0f1fbe6bd08d72e50d7fb4275b331ce1e38953d32547873069fbcb0bfc26697e778d56bc375a04e90078024428bf8108c689369d225b5d1ed2ce25cc2f78b}
\pessHexLine{83f4ec12854bd8f32ed8d160425615244d7b51525766d4061b3a980d350df5e10d01e883b7a9355d82c1eef6540aee8b233a01c84d0ebc26079fc05b2e2b4efeb400ee448f5e6e81023cf3854aa81f71fdc51f2990f12e496d91b21e91d3da6ab3576b30eefaa0b56c63bd0152546e465d3c1212f79c252c18ad820c72e6acd46f839c568af59480968dc22eb2a7763e22ad42a5e0e2f636ad6ab68bc6d81c86}
\pessHexLine{c1c662f2ca7ed35c4863193c31d179aac7afd349bfbd0be84339c121c309015f3bb415c92c1b2898e51cf84aafcf9ac9a9250032543ff01388432aad71d699404f1251f0e3082c150c34c794ba0beb2deafaf69aba5b49810b74533dc70ee53df104925aad65069762a1b0f1d5f7299dd84c880dca95204959c48a7b8b803eaaad19397d470821eef3201f0df5146bd56c33839e2feb5aee44b2adf1c56d373a}
\pessHexLine{ad486a33223ac81dcefe1b19d6e986dc0a5d613f2d9d0e8df05dd2f4090063bfe792482331241fa20aedfdbbc51ebda3cc6c81b39ba4f9c989f89c7231907841996cfeb667aff180126174eedb0317e5d549dc7343a00747c8c83104d435274ec440c7f10e6bcbf62d0fd7aa0e655be2dc6c60a80d4c06286dc03ab64d0782cc413a0b4087a1025db40d080e670f541278d76f7e2fd60140212be8d9f8ccf7c7}
\pessHexLine{3f709ab18e3747a0e1edff9c4fb77bfba0ed343f13e9ccaa7f323d62990e2770b26cd121d7707024f8412673ae460ead2326eb68cd0f1be2b2ac37ff9f76e04ebd578c27fe3bded93bf03c037f1ddea7339d6b946ed0de6d5b7eb8bd701afc5c7c40e737eea47b37cf0e72df2e1294a9960f6cd8f66cd0db80ba0d620e4b62badd1917e6e4fce7a69f59977020908918abc891d6c15beebd7caf19de62aee4d0}
\pessHexLine{8d7efebe2873b5929d9cdbbc71011cbce3a7047880b2cea70e60f55ba81a61764529d7003de9eb1e5478f68036818360989da213b410b49ee04f6f5bd6398cdf757809af73118f7aafb411030778dc680666f11b090915c762e25bc87f7250a303b1fb1cfcd6e2a10a590fc2c315f936c315f8e01511f00a211c31f84108c3e0a8c12f548aae8a3b8b4cc0a7804e0f6d9af705548e1cd74a2ab9a25ce2d291cc}
\pessHexLine{f06de766964460771bfdb1eabf5976c8a6b65f85efca3c48cd1da65f77a524b6fe7e5afad64885be077a96f23e2899a1d907a9cb4e40e2c5a92359a85e66ee4d8eafd18e0b5d28be6b9de43e482b9cd8a31040f249f8ebd36def83fd11fc81d16fd9b1d4432acac38f571e7fec809bc0a784c80bffe67737a6c8bbe92aa8db6b20991e11029c16cc42ac3563e4f56cdc928ccbc68ced01f4fb871057f7dd2fb8}
\pessHexLine{ec28370183fca685ea14af88dbaff8e0dfad53e4374b8bd7baafc7b77d0835fe9423a44f9a7ebead32459f77706480be2690a54afb65b3c36a87e826d6050e34120887e2db21f2763e46d73edae3b8abfb40f8f5c4e6479b021fdb8e45d714daef59d02a9d4408a0af043817f2d8d2b0290bbb28743324016c3705bc895938a08b162eb967e9c236edf62e9b74cde41a419b82dbeea09c641f7709bea1465f6b}
\pessHexLine{f9c5e946eeae9380e870a035312bd90a81e04e7778bcab93442ce8faebeda1fd084459ffc2a1e9be73d806a6de42912892c03a1c770af12a4c33ea65609305c759e026211e9a77aabc09e33b3befdf59da2c37bcd45fbff90ddd14e8af6eee4c4e57b6bd349df05f5b0cb5be9e6abfeb260d7437547a70f3ef67c2858c37c1b0f9316034a2832db76b6a991deb98f177ed6f24d00692e41189f645b9d17a09f6}
\pessHexLine{7a2e9d7d7b70907620a06b377b47fcd0a7983c90734fba1b9c5ca13975de7671f86e78bf8f4ce269108f8c60ef4fde21b83fbe3ff6f671bf3fa6dff89cdc871f3046a5e840f3b68b4bd4f68ad4cbbd35d6bc8d8108cb9908439ee21cb57ff172e70621877bddc9363a697ca48ae496bf3dfb0f504b030414000000080000002100e41decdad00300008808000028000000486973746f726963616c2f496e7465}
\pessHexLine{67657243616e6469646174655363686564756c652e6c65616e9d55cd6edc3610beeb29a637d2bb516037400017eec58891a24561d44973300c812b51bb44295225296f9cb4b72040af058abe40dfa46fe227e9478ad27a633b01ba8715c919cecf37df0c55d75b17e8a5f2c13a550b5d7e67825c4b772a4ca31a11e44fb2b6d7d2dd14c5d3275fd1a91d206fa877b2174e04650dd996c2469234413949ad7a0b}
\pessHexLine{b98641aaadf14387ddea266968e1d692564e987a5316af70e2e11cf2ad54eb4df0049f49f15a79b5d2927a2d0c09188d877608fd0025b85306ab1483b3b5f45e9975494f9e164674d2f7a29674fee2e2e25e2a6facfba5b0bd3494253f8f7ece44a7f4cd74f8528a462b232f821bea30c0fba97559e7b551ad75dda4fabd9c6f9d4bd70d210152140817573a0a62ed2b652aeb1ae9e8bda163bafdf0d7efc47a}
\pessHexLine{acce63722c6c2d19cee9b820fcd8a916480775883ee7c07d192d51cfcb6ba107492709212040c727001757dd962e3f77b74a17afa0590b2f618ab62a6cb0fd8dda416b3af9965cabd3def71aa615ade2a1575d4f971390b07b516f64336819adfe80222f5324cbb82c6d7b662af96bd589feaa281ad992d0fa4daeed9dec57589d2943866e3ffe19cff8838850344a2cfd27a57fff8e5fe48c38b50c04abc8ff}
\pessHexLine{f39065559754831f012c1121b1763014629251a18ef291d5a028f009df10ab4b23c000a19775b90579388739e67cba7fee6c53b640209aadad0f8b3d89370d2f41ffc5d70738d6d2acc36671c477e4d8613316670f22711fa2cc903b90b2a96f58ee23c1811cb1dc3e094ec179794827e92e6eb723d505df41504708e6fa11324d56f9ccad084f62da9e5d081239ac81bdcb5d54cb3dd28fc480af488ae5e8fd}
\pessHexLine{2adb6ca3cdb108c7f44aace10491b0a9088f6487caf0a92c89ceba4ec955e80a96db62cc2ed91f59fda95884203083660cde45cf2dbd8bf4c889a7ece6abd58c46fc89be47d2736a98736b5769d9862c5726380ba355decbb7a20e13bba66a0ba4921c121b03ab3ab0229f2183b8c27ceba50b370fd32652f27ff4d53d1ead22244774fbc73ff4fc8099c5215fa4ff03f6ec30ef9f71f0785c1ecd506cc4357a}
\pessHexLine{05339bc54ecced9a0a39bba128fba4ddd85e9bf1dc59b157520861ea963df777f057a6c1608e2f0fdce631160797517a1a59f9243e4094e684da4094234a617777fabd8add3b469355e2384de51d238915f6cb1f452845d354d6c8aa1bf4d55e71d924d5b2c207f6d58697016f9dc748dc896bdb7554967c82af519d9f7a2b54a3bb34b5923405f6851937463f5fd9467d96aa32d13dc7310681c8638cf1e362}
\pessHexLine{f941ed18037fb49ff73af86c30097a0cbcaeaf30e21f6af70c5a7a06886c27d7a22824227afc55fe0f504b030414000000080000002100e84f69ff96050000320e000020000000486973746f726963616c2f496e746567657244656e7365466169722e6c65616ea557cb6edb4614ddf32b6e77c39a62e27617c00514374102d88920bb805dc31046e4481c889c616746b29820401645d16e0b14591559b48bf6}
\pessHexLine{3bb2ef47f84b7aef0c2551911f496b43d23ceefbdc0729ab5a1b07cfa475dac88c97e973e5c45498a75c9a81d153c3ab48de46f4ad50560ce72a8a1ef4be809726978a9b0626c8db1b4b0753a184e14e6a057a02ae10501b5909b0c239a9a63601c7cd54b804b8ca61ac5d11f13c37c25abca88505a93c970cea20277de08c4413e094c4158d258350ae3715c4b2d6161979e450919ea368a9b2728e964de1aa}
\pessHexLine{100a3818f1c35c582772305c4d0514dc82d2aa97373c971964dcfb514ad7a4d07b10295e095bf34cc0e0c9c9c996eb14a448d72875376ae0291ea3077ed12fa7183b575447fc0a06e89c792c8d2b72de04014361653e4789952c1b1850989e715bac040fb99a1d6ae58c2e03bdcdf02787c772fab2a6186b63a308bdc87455cf1d1f9714e58c421fe80f4b6e7da8a2083158702728b2da880aaed0ac51c9c7a2}
\pessHexLine{84d767700e8fe0b4a9c51bb8788a71c7159c5d6ed6e7b87ea195a86ad7e02602fc6347c8437e9dc5c026b83efbf0ee1cae7ffa15ae7ffc3dc63d23578e752594b329a9fb4ec98936180b527a14a7081b1a0b1338f002018ed64773054b38f806d87cc57305e771f7baa1eb09b065d2a0b203183728c462d2825618cb0be468c993bbec48360a92d6dbd4ceab11a6563ea21d9d62e6a6d5bc1ce105f9ceeb1a35}
\pessHexLine{b4e7449c6935356026255e4a820b8d1f7d1a61e3090d26ea2e44955c8a7cd4fa8c20dd041123e4ce7cd8e932868beb9fdfc272e50bdd2fe31b003b268096c41b7b663af7b42d98ec9f3f500a1d74200d62bc59a7548e98364770dc05f226088f51c80dc85dbfff0bb1bb7efff73de86dd46d0164e5b4e21f8193d02f66bcce2ea368c191872ae2f595056dc9776c65e8c96f6f801de276c0b1608513c682a740}
\pessHexLine{cf67788c0471c4c76323166df36bc842e6abf3a4ed6170980ef033c48faf210b1fde11d0b8cf781de30efd618c4e663e80e1aeed7327f295201ab893208e723181229840f804f4d8caa8439851e6a3a23b0b8d9d3e3af8bf8678dcefd5d2f19ff9967f4af1279b37d1f2e78375d85076b44a779eb9392f47bed1a3af87e9a4e46e507295fa239233c30ceb04042340d0503dad10b3a576d6e3c51eeecde2bdd9}
\pessHexLine{de3efeafd5ededd3d4eac19385c0082e30bfb4814c6bdffcb1f4e67e8c6013ad3139703f914ae20f8e8c59983dc1483c37d645ebb966fdc00a8305679ee059e1871ecec55ee8b1b9c18ca6c142987253c1ebfeba9e99124b87bb0eb01e89d54ce9c343eaa79b2d0b5e6e12201812a2acda3e3df0c55663b179f85a5feb7481e6b33510233cc15e87d3c435718a637493d1c4de2e5b191b45c38ea2a1a7341b22}
\pessHexLine{8094021672217c0f7490b7e852ad8dda4a37602fc4f7c2686fcc28c6587843b6193f87b5f89815c0079c31863da84e828fd8881213278b386165526ce5a5a9d64db8bfdb84fb979f06a06fabfd9d6e2a7311729b51561027098b6f988e6c3bf3b77a6ae13bed469637a8e84a5935d9b99ae832ef54118d9f2bb8d83c0f249de55619772f7c01f8964817dd4945c326efb47274ebb2d5e1a575c8c27cf443b16f}
\pessHexLine{a65bc31e7379653c12a28be4508dcb5250a403ce6d36a36b08e46d39adc4e815d222bead1521733ecd0c167a5a5b06abf6e8d5c6bbf605b2ffe2ec70579869e5ac404dc652e59f653575e25db98bed49bb130db1c41eb716e71f84809ddd334330bdcfef2309f9ee8bd9dc94aeb7d56369e24e22e3d23655b55d9ea5c6970786cfb9a56d277828b78f0b12c777fa3ccb803d7ce46b707f5d86b7d416db14178e}
\pessHexLine{e2d8e30ebd5541d22b0f7104c5eb026ecb3e35a253c70c9fdd0d0e94b865befee5cf4e1ff7e63c605f7ff565f0626f3fde3cd5167c81ef2bb4f57edea10d262db87c537c2db4c93a8feab959e7250e3c7a472aa248a89c3eb7bceefc0b504b0304140000000800000021008d28ddd2ac040000cf0b000026000000486973746f726963616c2f496e746567657244656e7365466169724275646765742e6c6561}
\pessHexLine{6ead56cd6ee44410befb298a9b27c978498e410185c06a91108a92a01ca2c8eab1cbe34eecb6e96ecf647641e280105c9138ef85033c01771e254fc2d7ddb667f2b7bb41281ac55d555d3f5ffdb5acdb465b7a258d6db4cc44957ca52ccf597fc1caf04b21f549a722f9949413f85c5a13452fa61fd1b74a168daea96b5bd6346b3a951b6a14d9924975f50c44a1725acadc9660149e5148252d4fb550d704cd}
\pessHexLine{958964b85140f774262de5ce15324db5609dd011d45a435265559733e55d5dafa815792ed5dcab9f35b6a4aca9db8a2d47c25aae5b6b123a6e9a6ab02d347b91ce322e30bc6667536af27ee45a2c7163fa2252a266d38a8ce9f8cbd3d347c1695a56b481c7b16ee65ad4b4290bb9e1fc8a455e49c567a5665336554e276c64de415f2dab5550e72f1d5673a06dcbfa84af38b3b251916a54705bcc2a40d253a3}
\pessHexLine{9c0b84549fbbe0e8cd12d81adaa7af912ebafde9f71f283ec2f158c02b40a20d798909ed1f4444bbb44d47c97192099d2746be667f3eb9738e9d80e95afa46584f9b78a14cb4eb1bc8000232a7387b6214b55a2e84f5c002dfda79981628966778185fd3120c88e0bbc4d718e5d1edaf7f2c27f09fe8cd21ee2bbeb1e0df4f50126a764547744db73fff4643760ee963a75239edbffc48373bdeb365afe86602}
\pessHexLine{74bcf281fc40313cf14a9dbc8392662b5ce854e152fa98f49a3b06212c95208bb6ad56de520acc6aa6d4ffc5b3153535cf850b532aab1b6af1558a0553d9c2f13659a0151dd800e37e8a9c4b2f25ecdba4e2d471daa4d5a82e6d57776d2e50468dee8d3e6ab6123346633ec7538d2fcd686ea6dbb77f0efc9dcfd2dbb77f8d428b673bf2dc0bce69be1119805694864ef13300891e0b6bb9598b38bb423a63e3}
\pessHexLine{668342250e8db21dcfaa26bbf63460aae6b6dcde9d78b0b77ba43b25173e0b71818e974e8f98fb0b74f0e93aef71eb2add048625399944d1d025183da14b9ee5e0ba56e3105e500d59e8830ff35e941ed6ea280052d6286375e750c5e99fbf0719aff393006e600478a5b7bb5915221f53f1c8ddc986fc300e3c091a435d3f2cdbb8d83f70685ebd0bc22b346cdcdfabb94e5d2280abd74d773ce9494328de74}
\pessHexLine{a810672475462c069714d53a27d6e3f3bfa6c53ec889c7af0636dc433856422f14aab70d03ecfc3d45ec4bb616362b1da6c4420372af68293d08df63a3fa0646c0bbfe8ce5c2eeb4e1696c7d386953a46e8bf61aca89dbf7533ac396ae849e4386b0a8a756b48ca637ac31f7b198087bd5aff2611b93eed40e4ed8e06e5bbb4d1db5e5cab82705ad37f56997655825780e283c1fe0b7e6bccbd857670711a8f6}
\pessHexLine{cb79484fd155553a7b7772422ae004b50eec1e451f8fe7ec6d41c19170537217bf3dc2480511a7ad580ffb77e06fddcdc23024425be506cf25efb71b814bba7013b9eeaa5418d36497e3041bc828f3f0afb0b43772e14dea5f50a0cc5669260c9b7b993c70098bd6bd73ee56c27dbf0e3e209ba3eb1bbdb2a9a8e798b692b6fff65b32a550303ee08bf2d2ed33efd12801a62e2a4f71489c5ffacf1120bae8cd}
\pessHexLine{ece47803a6fc5d40a10c627d57bab6d06cb1c39f1e2b433f857e49920966fdfb80d9fdaf616f04d553020c284fab452ec3a3ecc363d6725e3e167478daa23c60cd4d84286294037e4fbf45ff05504b0304140000000800000021006baea6e6461100003542000029000000486973746f726963616c2f496e746567657244656e736546616972457865637574696f6e2e6c65616ecd5ccd8edcc611becf53746e}
\pessHexLine{e42c77bc3b08745865036b2559726044c24a860408138243f6ccd0cb216936a9d959dbb7c0486e418020a7c09700499e20f7e44df424a9aaee269b64737e56769215a4e590cdeaeafaf9aabaaa47f13acf8a923d8f45991571182493cfd3922f79f15910174f6f7958c1fd513c34ea094f05c7a12fb3649b66eb3848f60cfe3c8df82d8f46a34f4e7fc65ea49ce5abadc0516c01644ee771c9384d1b67295b64}
\pessHexLine{052b579c45f826cb8b2ce45155f009fbbc146c2527e06254f0302b2256f0205cf188957178c34b560639172c4823b6e68180d72206a3e23428b62c8a439c002e3f2979b1869b09db64c5cd64f4085e5ff3ac2a593087650816c3dfb02a0a9e962cccd679c24bce82b2e4ebbc24ea79c1052fdee35c49029f62603acc442926a3d7c07b9cc62588858915903b2d7812d0d24a2e700dc17b8e2b8c0b966d527a8d}
\pessHexLine{85bc28e30588a484859e7e324a833517791072f6f2e9ab573dc93fd5d21a65394f19ddbf8ad5c5a36409222a57eb2f824de7ce6b100f7bbe9d177154936036e51359e3c1cb225b16c19a998c5c5729eb3266dc83cb6b2eb2aa08415b26bde73c889238e55755b40495b539bce65f7152138329e7c13c4e40e371f8384bcb224b986172a3344b51375519cc13ce847c4dcef438090419d86804ba790f52458167}
\pessHexLine{055fb31c8cc20f960507dd7df3885db0d7db9c7fc7de7d16a7255cb14733e6448cc383273c8c23a4fdf46bf6c865ce2ddc83df1723063f9f221d14f023e6b388ddb2cbf62d0eb72e2ed97ccb8a0d7bf7aa9a8b385d821965e98427f11a5ee1b33e73eb203778bbb272575f5f5939bd72893f2787fbc40c70be40ced987efff084fe1f2539846f279059c22fb395be0023af739dddfbf8a603e2ff87b56e04a9c}
\pessHexLine{1426f8f0db3fc1ac1b812c80fae467a05368e53e0e72e050d954ca36c29d9c8fd5e7377154aee8a6261c14ebc7e8240d6da005373f0b42b055968ea7bf99932d5da1dfa60833a7b088dac9012a788cbe8ab0c26fe12d26f224969e1c4411f8b246962d024e5401e4e0a261fc08114aa18b9018049696110464da549735f57015144b13740860d0a3d55ad0070a408f72b7a49c12750f7001b4483ea83d506cc7}
\pessHexLine{ff26cf15d7388695a4e21739f1e4bc44c6376292f07459ae5cf6ef3f23f5c6e622be684434cc4c9f136705777633a26c30ae177b612c9c86c01a3542bf2e102a25ed8b4b78130c0c542336bcc0610d9192ade0692d5a47fb9b23b235576f4cce5d575f4e3b8bc57910a08e5aec3dd7102c6028736458e33d63678e253e4e566d21a2e702bb2b76f9cb46534ad3ab462e6e1f4768a93e043440c7a3962bc1cda9}
\pessHexLine{45a53899485297e80c24f1de72ca60b9545460bc040da085b0a189793b96ecf3af3d129962dab30425c58427a7f290171f106b06d380432e0b760e5720307e2b0da54a175912d59253dc68f3d113b534e8bf0f928a2345091366b04044f407459d26db7b08fa8562e605bdde95ba6149720264c191537dac3d356290e45aaee4f4cd1a4dce25e7f22df6b641cc061dee1201062a1e148964e712a237d762e821}
\pessHexLine{3f04a34df3c12949727eb6f0310153ebe18d95294d9b64e02e613cfc2683f0e117ae5b40a6cadef119647370473f8507c52219522e62f8b12b937eb44ae0518dc11f7effd77570fb05e42729a2e85c3e13d57a22e23bde7a6af5c32139b89337c0e155564154721c472459a9722b1c7072ee8e2934d3071d4bd30be41dfef94b23c68430163ed9e7315c4ab1a55c6ab75fa33705790ed291962ca5390c8c45b0}
\pessHexLine{79dd0213749f36faa174fff54f44c0222357d7333844dcb71041eb2d0b080c349a52f0e7b4f0b8f4e752723d4e0c13040292aabfa01cc3887228810fdfffa17601292c32b0e7344042c9af83721206a2f4133e59e7053d6bd6c0ee8ca14eed9c52564738e7e0c329bb330500b6d565a8fdaa9cba0e3660c8abb9ebb6036a817213f7803d7848a9ca3d822bbed66c5d1c9dec0c243d2eaae85b76e681f60cd0eb}
\pessHexLine{8a943cd6656734f8e6e4dc33920e784dc5f20e3c1b0158e26a8663d74119aee0721397d230bf25ea8430525ceaed9be67d358e58b9c391c3ce1155ebf556717d07f3163ce741f984e760a816c76737ae6b816bc9c97df203e7a64ec1254275167540a6000b460d7412869b0686e214127052e78d16e3b7ec8e17285f9a94309ce2d63b39bdd70dea34876708c753fccc0c37eb05774633892a0c513babe1e95a}
\pessHexLine{998a996b0d4ceccf614d72ea2653a973954c3e0804f061351cc96ebcb2d8093e184e95d864c286b57f6ccad2d57d3b79e91ac241ea542bd89d8c90182ed8a08b6bc7ed29ce8c3a993dc3f2d53df9dc847509cc1fab1b95b675fdd61f76caff41b2b1d3a90793af1b23edd031653f1eb131ab931176c26ec67542a278e8a724117eead1520fafa9aea029aa9bcf548140123e28b3d969a52a483fc4ed7dba0493}
\pessHexLine{74ce8cf409648977c6d72767e367cdfd87041c76cba4fc0374016b36250649c80da66bd727f2f73376a9251bc1cd67ee89d31e7e03776fc6cf94bc5a486540501045feba4a660f5911a74b69d16a216dafa559dbd9e44ef69ac5d699102c6ad6733e9595c93f4ed9c92fb8ca2e7e0cb753e23233c35e6ed8f3c5766ea8b4f30674730eaaedef4d9a825837e77ba813647af090c10ccb4011258efd7516f99874}
\pessHexLine{316747e24952c23cd397acbe1908f8118577c9bacce7120868a0ec225eae70cbe37712b62c0d7755e8ee5beb8817cc824a086c293b084a6855658cee2714613339e289e0fb73a2667ab737c802b7288bfd19900244129ca4a55eb964c3194efbc6b406b3f9d697266d9196dc0d180e8c537a8a9217c525073b83547d51326e2631ed540ee3fd4184a485b4281d9b46bcc9b35db9ff4eef396ccf5efb3998356e}
\pessHexLine{cfbbb7fb260fbe73a83fb4ec605fd0fdd87dbc613fadad7ab704deecd3bb1e31deb57157b2c459ba3234d0d24c304ce0657e23d951173ddbd8e9b7a1f22330cd21f391de8a8ad9a7362ce95f656044753b0e2236c808fe494bdd9a13ac129de6226ef0c54316a45bfc98f0080c802fe25b55a997fd3bf4c518b6784d87905a03c05094ad4f973ce5856ce065b9ba1254d337b1759e45db1f195b49c696cd6e37}
\pessHexLine{039628ec3456666c4d276bd020a4f0f2ddc957599cba131944e0eeb4ef0fb88e037011948d0bee60a2a51d382974ba6dd684f165af5e5acd90de46354f24fbfabe01dab3c6ee87665d24681769ab3e2c5dc1e8b3f9ddc22e291360ba69354a21bc7b3b9382068b7a7a8b0d6081da78cb1ce5ee6f5df3f2844dc7d4c2365b9682977e26b50823af792803f9f919fc80d2faca003e7cfebed5a09166d1e6704263}
\pessHexLine{5246f5acc7195f2ce23046c7486b9652d7bc44ee1c27a5da20c95ef5d29a2163a3c1d6439af6ec4aa7c803faad47179070ca8b6c012eede5309a56d2940349298f8a257320601dc910268b3a873d481f6e4b44c6f801098d5afbfed62b9e1ce40dac37cf366ae129372540976f67031e57e856f94f19860c9735c390dd96c6acdd5635773cbffb5b67f7df50ae4d05d42bcaa24285f5cbb5946283a271b40506}
\pessHexLine{36067746ecb460199b52f86a573421a14af912337ba709ef844172a7d18a6d3069b732ac0e77c896355e12e6abd0a6f6996ae81a5488e3c2c6e92020a6190d538a32d522832872614c87c1a69e8b9b9110ac0a923e34ae3a1ae28caec1803ee70204ac6f3875e620136d018f4d61d45bb71a6c66665dbb162aee200db175cac7f4243237a0a0484f4d4dc5f0714d55ef47d5262f0995027d704e40816e52e41c}
\pessHexLine{796c00d04d116448ae974939c347075cbd93ae37cac8156ef0fddaaecd3d250a015723131652643d82b40359551168d528b5c0f607721f99cb3b0360e74af563e1c0a744c9ade91a026bd853ebb4c1e6dee576ac86f89ad676659b6a3750bb07497849f0dfa27ea9a5acc50fa051fba8ca0fc0b6cc02461b851aa8a031edb4b8498c0753e3a60838b855a522717723d2a9f2993b519dbb02de8af214b77facca}
\pessHexLine{4f17459696ed432274ee6d8347da0221f87a9e6cbde6bc8c3c39e68dd62004cc10e33b958f2ee8d449b982548612e25b8e47e24495404e5c14c156e8d36a79a053d8c5688e79b4c80acc002118e1d909351684f29e034302cfd455099e8249b2f066c25eaf62c82a858628b8cf815f3ec2d917312c4d25cbeaa48c8774602ed8ff57299e8c01caa29a0bfe75050009c2c1f3760c12394aa3a997d4e0ecce9331}
\pessHexLine{20fde9cfc78e0526eabd93cc6e7a6e6f6689af7859e5130df384e8231d8e4379d42ce185f0c30cc401abdd5720c0fa22c53293a99104207d1c2e486f5eab6344840a086639ec8cf2c9d4ceb0f3606c29a1b6d1edc85592039ba26e25e6364c934164a4e0ec298eb52c482ddb57b213fb8b229ae215525c5449e2cf756355d56bc38024ba4bd39a08ba0daa65b7b0f7176a503ae7d3b19a59a17d2b4029008441}
\pessHexLine{98681f427407c43e35e21e50748e243a18a66cb39d4fd9951617205b8ee2ea4d73c9ac87073a362653150464d07795eaaa1391be06b267bf682afc0637542e029e152a9b415d554a5db32aa02926a4d71eabb858a5a77e68d5a9d2b526a2f0ede21837c3191eecb2854b786c0122d7281093a4cdbafb5e3d3d6049b3b5f9587bd64871e4aa016061d978d48eead714bfb06986609f816ce924462873f1fa00b7}
\pessHexLine{727d2ad6d34851019cc43024c682cd1a709f20675407197d74db7240bb3eb4d5c4872a7d8394ef5561d115927a976216483038720892ef66ec9b509f1b7e918b4ef64fef7d37d2ccec0b529a5f994d58ca3b52ac78585c94e82ea0f108cfb16710b1192415150c6c04720a4f4f31641b929106316a920488cfd9bc159f411170534ec06f633c9f8e0295fb3260885d4b1d48be8697b45941188455c9aca8dd18}
\pessHexLine{461f53e7ccf61d0ba5973a67480e63a0d78d562d4f44b1de614535a96b348d5beb344de2234f684e1649b699a88c6b05ce8f7b54c91b1e09a14ef0871ffe5e7a771f7ef8876b5dfaf57d4fd1346d5b3a4bd33b89a1658f4f899a450aade331ef66cd01183a24386fe5da8efd1c0ce6b8f55c41a9f6d618c1656288a7998beec44c49abcc903359755ea80aad55a71d3903f8d62777a8d164b6ee60188a6c5822}
\pessHexLine{edad1c6e5a03b56b951c78464d42c183d7f99e4233a03774c62a3c260f6c4ecdde9f12c7c94947f1f57920645b96d565bfab7ec76a362ff6f4f2c8358cda89e11443c6b0af5105426f5a5524e9d5aa2be7237a7c767d98daa0d615eb34bfb474cd26585fa05466594956e520b06e82dc27fd28239a58944ac894af345f4a527e8f07c346cd5d885cbc9848106f7fd3475aaa577f2d497ebd4878b41d0352183b}
\pessHexLine{47a644a20c645b623722c32f01b1607734347427f65a81aec01f6704caebe92b43164382fc55397bcbd54deb9445a6895976c7c371ad925e0f3fb1aa6776fcc9cd099ea42fb4cf01747dca9c770a33d7bbba433a1a8d9c8e6f68c04d4fc57caf8708ba7d61f456663293c02f7fd91b0d9d1afb0924650715ba31e79bda4b336f5dcbf67021c7bcb5d4a5e3d2de7bb84fc5fd90a644c7f2fcffc35abd40990d48}
\pessHexLine{6558b65a14978343d27af1c64a8646ffd88b0263e92d69a032d9a8f572a0fa675b8839f463991f6aa13d1868a1d176c9aeb1b6f319e66aeb8728073cc08edbbb2e5b49f6003350bbe4368b6da9eeecb769e7f51a8bf5b49e670d2cfe57da4e0dae9a5d27bbf48fea3ad5846bb165f33280f80129b76c21455b0f8585179080d3b076b7ad69848c3add18c7defa71f7b4671c4b27481f7dd3a7e8751d0655d32f}
\pessHexLine{04f448ab7291ad79e3da60a7611646b9c3adb8b2e922a1546056cd4cd3d891473f507efa60ec70fba73e1db97f1f0d46f3a508961ca409c9fb9702df32ba93153ea3fd1595c6a96252b78fe8457ae0ab9767e6f4ddb94eac946d841ba898d92b7f0e969e0f03816edbc3a8da924f4c77744f86e1a1df4c6993b52257e725b9f1953f9dfe9563fbdc33c49f938bb8d27c5d6d3aa35d5d9c9ebdad7088f64cf540}
\pessHexLine{9bcfd909103993fe8e726167ccaf3fc343b81e75770ac8289ed6253cac3fc0cbcd7681f22dcc2ecb9f10eb7e25e977bf7bebecca235d66c7c29e0991e26cc7f4d4aa1a82f8354199c2d69f6d90e762860cf929feddf71f0dfc07504b0304140000000800000021008547130fb40a0000f41e00002a000000486973746f726963616c2f496e746567657244656e736546616972506f6c796e6f6d69616c2e6c65}
\pessHexLine{616ea559cd8edcc611becf53744ee2dfd23bb31b47586b12d8bb366cc03016bb12244190080ed93364967f6e7266766318c82107e50192ab2f0192bc419e679f2455d53f6c7238b2651f064376575757d7cf5755cdbc6c6ad1b1aff3b6ab459ec445f84dd5f10d1757bc6af957712ebed8a61bdecd669f9cfc8e3dcf3813fcfb6d2e78ca445cddb17d9e7659cbe22a651d4c16f5261679979579c2babce4f5b6}
\pessHexLine{63eb3801de2c169c3575f150d5651e17b3bca2056dfe17188e455cf28e8b36a42deaaa7860fcbea92b5e7540cc1431ec98d6255be51d5bd55bd8326f717c06926ff20ae8aa939437bc4a6119aca173b0b62e76f0b7a26384ece49359059bb54d9c7076fde5ededc1816fb6d5ac062e4c4de0d8b5a8372023b369814ebf7fcde3b4c82bfe3c13bccdea221d4f282512dbcbba4a049c9698f46f79d2e575158b07}
\pessHexLine{76c3db3cdd822c650e7a20b2cf8b4d4d7abde17fe64438ab60615d36db2e5e15a047353a6b44be8b3bce52be66719a8acb9aafd7cc29d915bb608f7ffb87cb2e96ec6c717a7aea3903494232250342f7ddc25b6d933bde5dc60d0e0c9812d924d77e3b1cf7d91fbcd25ffcbe17094c550b5eb2241669b4e245bd674e0bebbfca61fb4eb271569aa193e1d3fbbfb2fbc7f7efdbe0fef1efff5ac136ac0d713dbe}
\pessHexLine{f973dc75f530632c6e1a50952339114154f008ff99d35d2cd538f8cf86c316fedc05fe6bb0df3dcbeed9f28f4a84b0e465444461d908207c6059bce3b84bc62220fd8cd525dfc4aeeb861dd0b5b0739b97cde111efb8a8781149953a9539d31ecffb2d049b7aefe0f5396f3b08a78aed5b18c97124dea8d70bd8014e27ca979213454a4b930c5cdc65a007db22fb362c78b50152786ab76548f1a5b55480960b}
\pessHexLine{7c83c92ebee32c0f77108a7242a88954d4cd60a2541392b11abc52837a0f357c89c32321d5548653c5904b8a63a35091ce28e234cf250b644066c84076c3814e5ecaa39111d89b2228df1a5a108ca8f19f9444b21a552832fe3d8e2475b5119f8b0d5986c81c7a421d45e05a802851af16340c71107bf646af50646f59dc01539a4e492ac2b237c55be53a46be2b2d9d34118a483afd2eee6804fd9766f02466}
\pessHexLine{15c604fa7e66294e8311ca96a7239d218bd6529b2fd4c3d2d65dacc4a4d3c87973a06d9b579b918a94097e8196a496ef3b44e40b7609a1d9b0255bbc73327fe12a09928ce2f2dc5bbccb966aea33d26e53ef234015509e0021343b182d3ae6ec0cf400bf1d80c133e4bb337c8d8d3497deec4d8d3a397d06eb940c309277f92eefe4b281ad9aba2ed80fafd8eb0156fd08b1da5e4b8c6a00a25e054d782d20e7}
\pessHexLine{6110b7377242c0c4eb4098097e8fb17fc15e87df41722b9bee41ba1203b0a18c66b133cb1b4f80c949777858a7dfb01f7e7cff6ff68a808fbc075dc43fb7f450afba18b2e8e34fff1141261e7ffa2fce9134bd5632f10447497a403be186a0957ebac8212e9a1e9ef191e470e94189421cd089c17fcb6d11d5eb08b84490a1b38eb83e51d8a94f0c638ddc4e1a8caf01045050d82fb0a28120f94f1188de8b94}
\pessHexLine{2414be7d3e79059c609d31bdf43c8aca24a1517e0fe508bc48212274a45110e09ee02e51dcb675a2fd5ff91cba26cad9abb3c9ab346812a5517295cbb041735feb871b78a894b9f1790bb122b473093a82632fbcb139e885d732610950146b506590b55052d431d401250c0af6f8cfff69fe9208c921592df46e60a05bca08321449b7cbcc3f5351d0abacd73c9cdca02a4a85150a2ebf06f06a0c5c11802946}
\pessHexLine{2a99c234988da1d45a60e700dd1cd41ff980cea91160b212536f1bebea82b76d24bda680a3a55467a4888a0e2543481080abc05aac0bbdb6e0712ba14731b8d5d20e46107b34fc4e7bae334009836d52d953fc07e510f04fe16727203b3f185a0952b29c21d14da1c1344e3a872563586236973ad1da70070279808d83d419114bdbef2955046ad1b775db6adf3740983e51e9878e91652a90b3c2027a114f2a}
\pessHexLine{039079a00f7fe195639c86ca79cf0ea896c391d22fd15309a00385ecc100e16584935d34d2e840519635261d8e4be37751b7afd1eba396176b509906689cc5e18262423141af487992a780eee913d7357e11a7ad81c281c7938e2c5fb7036d668c3cf731c20c9ec3dbcde06d187d7e1fcdfe40f73a19582522d6f38c6dab35b629fdf84c27bd99ae61e34215b0ed4755b0b2649595af2a017f4991ea9b518d46}
\pessHexLine{5a93e5fd21a838ad29eab755bec36afe6289486397cf8838c74b67996e1cb92842da41d16ee806b5d7aaa8933b9ab363a97f0341cbbc425b177cddb130d4abb16785d47db01e5a911e3f276647252125c109371d5954179b336cd8dab86c0aae3ab68a0d7a365877ee3d3df53eb221f49c1204f79c4fcf3d67e155f0fc6ee1d2660978cdd1ad80d699e33e733f8bdb0c3186d84b76aeeb499300952d33f18179}
\pessHexLine{ff1c653c22a27feef69eabef03a294371fecbfa4af3a8deaeec981c339d9a23f4875a4ab424895b70a5fe41d3a96f65a15c282373ceeaea4086d5177f21280f8c1719883045d8e102eddd2857da3de92fd12183b3991d72530a6ae32f0f20372a7b9efa8d79222ab45772278112363d671aaf0acaa770ebb1c0a8e3e05958602378887c886b65fd109dee2f0701f35f302678e98d1649a04338d88f72a60d122}
\pessHexLine{934ee1dd8e5bbaec684f89fc222c512bb5953155441b1cf0f76e2100a174ccacbc9299ea55964bba5a84fc11a002e15ff77a3d746ce134e4bd2fa028a7b3e8377300958a65c61de52bc2927e099365b95414b91774405eaf2d5f519ef9d2953f1c50b61052277191a89c27f502cb8fe8def52da9e43174e7f4b1cba5085a9b7070f9070707ed4586e1127eaa56b53ac2013697ba40994662883a0c8371f06951}
\pessHexLine{3f804f476a378b932c4036d42ccf64512351004af4ad2aaa75c18eb4d2a5c66508494886b5ca04dda5a84d0d3c05657015dc062f0c6fd9b64ca1e1cfdd4649345460f8b2cf82bf3a7d2b20b339e28d5953e488491554429876b5c7e877a914abfa0843263319245112214f7244bc890c83f8a27ac21ebe65b02fbcc473205f257ee53f05930e4b22a82bcf5c4b69504071b1230c551dc7cfe90db7a6eed7ce26}
\pessHexLine{34b3f09a70ee01dcabab5b4ca23872a069799d373ae591f4e31d493ee65a6d9cd5d4dcde12b1dff95700fc11351fc77e19a9a96a211219f0a354ad6491a4202adb1f14af68a9c1cabd7d0ab9f20ee1c0d60e70512ad24ed94f8f6ee6f09a0344f4e7cfa067416739730f520c66a784f268629ac6e9be41d2a3ebdc12bd49b61fec24b2bb7e31765ae97423838264953bbee80a0e2fbcb2ea89baf0aaa62fbcd4}
\pessHexLine{b93455324d554132a5ef3b46d31d41a9e5d829f9b089b3b1ea56688f899a565fda28ebd82c0717722a6143ba1b0554eaed8f840f25f2fe1bc14885ce54ae5d80cadd436d432eda5bd7143dc20df79c0df3438276a06c65d0a5ff0e1691427e0bb6e0de1250e0b7f84d0832a37ea8504249dc508e77888734dd1f29e9378ccabaaa353a6fd9aebf32c4c8c2f4bcc51744ee2b78d9e9534e596efa3cc4543996ad}
\pessHexLine{ea2161d02749abfe08746a0f7a5c09cc1d4360fa9c60a244454baaecae13d297f70d36db586bff8097becf1f1aeefdc8de5c428abfe5658e8667376ffb647583d7a5377dba22409e9fcab2e34c755657bae45e5124ce7d45f02978b9e7282a20b3bfadcc9fca6168d6aede2dd40c059bd5e2edb1954ba6fb370bd7ed4ead6fcfa8903485e31e7b2eb9e665ff51516ee0ab6f7f8769f7e538d372a3402a738639}
\pessHexLine{7da46139b99cf6141001effd66d00fe1eff8c7ddff03504b03041400000008000000210029f7c68329070000b313000023000000486973746f726963616c2f496e746567657244656e73654661697252756e2e6c65616ead58cd8edc3612beeb292ab756ac911d27a7317a81f82771804932882780036320b025b6c4587f26a9e9eed92c90431024d75dec719105760fbb2f9387e827c957a4a496bb7bc67612}
\pessHexLine{8c3dc3268b55c5afaabe225b556da32d3d55c6365aa5a28c3fabadcca57e2c6b233f114a07ea26115e7d265f75b24e6510dc3d798f9ed4d9896d4e649d51a333550bbda125a44e16cad295d4463535354bb285a48c0d90f2aac83425d6637a82df9ba0a9258b296b488bfaa5a1421812b454b5b292acaa64d3d9089bd3b283999cacc84d44adc60a04615e649996c648130717ab0692996ce196ac2da54dd596}
\pessHexLine{127a74574378611abd701e893cd732173b0b50d82cc44295ca6e623ab91bd402fa5b914a3a7ff2ecd901545f7575d0c00c4d003ad74dae45454ee8a1aafde0e3320796b6a8cec46a6fe642b4508f5ffaa1d2b6c8c4c6ebfc4a1a9575b053a97243e77cd4a7c214f4a8a9538de3382d83e5a75264a5aae5c32ecba5dd9fbd28804dd194d96bde3a05380274f7a73656a5506f755306410d3b40aeb362514a3232}
\pessHexLine{b508a657f0a814c670660481582cb4bca20b91d3aca653dafef0cf90662b83e119f4f9cfa773fa0448cc166593bea49a56262e659ddbe2ce07e1a0a11540cddca26466f1f1421a2b33a702338a6760d97f3c9d0744424309761eda82fc1e2c0e80588b4ca941e31e34f19528d560ce920a824c2ec9948ded81bef5ccf7dfcfb4c0346fbff3d1bd7bf7de7f2d76f14a65b6d839c823d355b151d7f2ce8723b495}
\pessHexLine{58abaaab6e4326398006d6275ef25c1020e51b2d2bd24d53fd219c0133d17e2dc46c0fb8f7716451460cbb772084b4fdf9bfe3817a11b8bad840254a944afe0418ac7809aa60f4b150882b490596a8ec9182961d6a6e3f19b016bd282f4779e3e481a717c660b4d48bc8573c933675ae3fd6b943c089cddc885d4844cb249264ba69bd3b7c08a741afe8c5b0a317bb2461a1d42d67ce9fa646e5c2a907d45420}
\pessHexLine{9ad1b78c0d7f21ac0b7552ca84ffc2e5516005e70f908c5738ca5b67d0e4b4700f7ecc86ad8e4a4c9c8a365135fea1c4930553efac389d97bb6ac94ee76f28180e6f395a0c630bf236ce64572f413774c45bb79c3bd48351ee86643a6704b05de38062214b33e6ce2eb9a1c483eb4a53cb148de80f64b7736f86ac3af4c937c4cd1b523cdcdbca2c32ecdc65fcf697ffa9a8d8fef2ffde6db18207b97c37cf7d}
\pessHexLine{210e0d6776bb552878bdf0c0bd9e32636eb9c7c999662e4bbb344ddac65012d212fd42d1fc2fce742bb2d7cd3a9c40c16fc0c86d06ccacac8032b8c05cda076fd84345181e783dee752c36aa9fb09b5825722d52fb3ba05499142577e8d92e20037a73b25a8100f658cbd756c9465f25cd12a65b744a2c286ea3b4dce5f8a832f0ec31188b16b8acf4fb98be26cc017c934a8a3a3a8671bf251af5b49d96133d}
\pessHexLine{bd59e7f5402c9fd35f9ff3d137adfc1bbd404fb618d1f34b9a7d83e9e7b4fdf1ef6e31a417db9fbea7753488607d1d5e0ed89f319a80e939a0fc9aa96acdbb43b7ddc1c7d258cb79edd7ff400f4fb8e5ed0fff1ad086a24aad6576e170fd86cee8eb30f6fe533e3f1b869c246b4e12985a87d3d90dcfe65c4beb68835a9a50de044438d46f8a76e6868339fa362aaf04cf1869e3aa2b134c46fc17b79c26bdec}
\pessHexLine{e3f5b91b2c4b5fb1f677942b175bc5bd22e35c375d6977b5799070bb8cf6a6fe84a4b6fb190d67fcc224b3c303dfde21d519276f25f207f5e93bd6647470198e213726ad43b61df8ece6ab1521a7b26824be2f5bbe9ad2ec1c9531b9ef859479cc91201aaf01611fcb164d72b67733723cc70256b19e9ea322064f2d098d94a4d0a5e7d179cd4f1544a646abb1dc0ca6a0ceac83df8153b5b6a75e191ed3cfea}
\pessHexLine{d1d1f02eeaaa0a7a7636424a5c6318e2ef0298e07982467d1b2a7bd11e70742ae3fb08f77e83c07bc87b384438157840ed9d9856ca35edeff064ab245d0fdceff80421ed4479a4e38daae7c4b4e41cf2fbc349951eedfffdf65ec0b4788cf5e35aaef1aaf41dc3df93ae60fa6a7ecd2a7d12c46c2456f5b7e8e1b1d95495bf9320060fc8740b6075f5c015f144a3d3e7ef8fd2dde18af186e7cf77b94f293db4}
\pessHexLine{918cb4ccba543e429f7df22adafef80ffff9f167565e4eae5e476a665a35de96cb035f2f7b4cfe1db9aceb81e77bb2eb3fc793ed1d82337729ec62f3564c702c8dff9c681ea23f8dcd10afb78848a6ac64a84bb9c45d3c7207eca9674aa33dd53010b7bde0fa5749cb879c961333dd08ddb214d6820f5ad4581b834beeef4a976f4ed2188e912bcc9badf5f74e9e9bdd3fe52e79f743f75aea551c5eef8628ba}
\pessHexLine{1be70d7b46993d125fa1d751821fbc3d3cba7a25fa2b49cf34979353345d7d6bab4301d21ef9429c67771ec42ba9f2c28e34b0fdf9dff706d2fab469324eb1eb3d378f1c39f1ceb88cbc1e7bcf4264e3a6fa7a1cfaf0b7c862a9afa4415f6fdd575b89bf7abafbc3068e809412f7b3bb91169c75e168006a1b7e692cac50352fe16c9bf9f5e4f129a833fccd9493f3e6fbcc18ccde80325e8efcffe66f987e03}
\pessHexLine{504b0304140000000800000021002e307dc8d1050000a20f000023000000486973746f726963616c2f496e746567657244656e7365496e64657865642e6c65616ec5574d8fdb3610bdeb574c6f72ea553e0e3d04758bad932001dad4f0eea98b85414bb44dac44aaa4e45d3708d04350b4d702e935971eda7fd0dfe35fd23714257f2f1a14451758432287c399376f1e295594c656f452b9ca58958a3c79a52b}
\pessHexLine{3997f699d44e5ec8aa2e2375cae652a537b23ab756aca2e8e1d927f48da8a45522573fc88c048f3b9a194bd54252756ba8b4aa908e84c66c9e63d84a494ee632ad64766685be89967836d625f47c29ed8a72f648994a2b65b4c000afc550a1b4c8c94a9151edbccb663f523a9377099d3d8cb4c05ea548258d9e5f5cece4f58a8d641699526a0a132f84b2236be65614b46dcbe3e35aef8c6dbdbf4408b9d2f2}
\pessHexLine{ab3a9bcb6ac7633b758934ddc2e4198da553590d9785ca5734343ab5b292cf36d98595f00f5353db54ba48c3cc14655d8969ce6879e32802964b8043999c791c7c19282e1d3da5170a4156b47ef7be47b1c04033c9ef11e12f167320cf96eb9f7f24d5aca0d225a9b0599fc4954a9622bffe72e04c21298ee135313693f69533dfced8d6cef21ea91e9bf582cf3d373dbc723003cce6086689c78de704603da3}
\pessHexLine{47985b88a52495495d31b5b0684903ba7f47f6345d910331e96ad96f92b986aff5873f96fd8daff56f7fdde7a9b4a896ad56eb0f7feec3e9c0e031e8486fce11d1e5aa946fe94d461eb177efdf525c344f80577e8fc762e0f0581a3678f4b90b8868795705501cad7ffa955a7e9d938767f31a679f3eee355825dc065478c79c009cc2f50c8c5334f882bccf182e01b2ab08460a05e8c247a7192b8b90c204d3}
\pessHexLine{ff69065b48151c0baff76b06210fb719f245835b574f11b8c3130ac1ba71066f4ee939d85d6c0b885312d468da1ab55aa2b0ce4b09d38bfb5f55aba025ce443cd14a492334095d62ccd79e14986c6cb950ae2093a6b5756474ce7241aa720452d592373133af1dcc829935c5c8987c0fc116bfc3461bef225aba41dbe123af7b49c9dec601da066a90f3b5d1b228ab55af83bbfce76ce1ce120c6d1ca4c36fc5}
\pessHexLine{05c1765696c24aec983c6e1b2d35b5e62d44c2851b845eed6ad356a774fec52f59f06c6af4dc9edb397d8d5320c9a59e578b637b2a3d69000f69728f0aba12d79069949816895b15451b0deb963baa1c1f2941a712907722ade8304c7f708c49310937146e400918c54d6d7d4413142b294a7bbc1937ea8bc2899094efcab61b994a13aefe6143fe6f74eae88de9f15eeffaf6e18913cdebd1adf58ccfb48d1f}
\pessHexLine{5ec480ded255273facca9e3bc4140470ec8c61176589f6eb68c5e3dde8453dad804fd28c3532df81dc3f5ecdeb5d0917b6a037b8202051666c0079c86d240002408402601e28ddd0885aac0396cf19f061323a8af8086b6cb018df5793ad42b7a5d8bf5824cda50a7701bad92bd2a3bd9e3f58ea7203e5c2c220055d21103852e22486890e6c1831f65482b43eb4c30b5ca29a3b1195fe848d8789afe7882618}
\pessHexLine{694f4a9c9920c430c9c554e6cebb0c8fc1ef4e1463c06a77a218fb257663dd1e7743b459d9fc8e4ce378b96d756fc4c344641918e72eb87be3d7f23b698d8f74d203ac3eca5d67ffd6dd62df1d052988635c41ca7e030aee157ddbeb2f7bfd38ef2f580f98998b50f15877fd7debb6688a7766caa5747c9069ba85e23cf59bb56488f7aea21d89d8982a38606a3417523fb677b788a7b9496ffc4c507236885f}
\pessHexLine{8b2a71759a4e42aaadcaf9bdf99c19b20a94dc3e2e6ce53bb999f4a784d7ec6ec8dffee8e07bc2f7c89e8712721c73cf0e71b85971eb42e2f1224917c638d4c18a4cd58e8023c506c26a2f70c5e3d3697b06faf7987f9eb46c440e77acd4d008afd429ce906e6bbaeb1d82c5dd6d4cd1196dc978281d8bf84755afab79f03920a47829e673d9c5d2ea6b10d5764167774a4633af8e7c956995d25f6bae8065ff}
\pessHexLine{40317870fb28ea9fee022fdd5de2fe0e36490d3ec9c45c7e54f2fe70470e3b4cbe974d47829a2999671be1f9f4c983d3463bfc59fff23b7df6e0783f84036d83d9119fd35ae5d9e4d6d89beb68fb3ab4c3909d32746ef684ba5f883b55d4c53509340b96e05a3317512475c6ffa7bf51ff06504b0304140000000800000021009670c337d5090000ad1c000022000000486973746f726963616c2f496e746567}
\pessHexLine{657244656e73654d656d6f72792e6c65616eed595f6f1b37127fd7a7e03d9d7657d9d88a5d042e5220715ab488921a568214086c81daa5b48476975b926b49090adc05f7d07e807beecb3df4be963fc9cd0cb9ab95acd84e837bba0b0ccb1a0ee71f677e33646451296dd9f7d258a565c2f3f887d28ab9d06320bf1485d2eb5eefe183bfb0a7ccc8a2ce2d2f85aa0d4b726e0cf2b39caf556dd94c69c659a28a}
\pessHexLine{2a1756b0549446306ead282acb54c978b9ee5d4923ad4859a5c54cae62f683356caaea3265d2b0ba9420a360b2049acd804916c2c0be1449e24ae835d37cc9ac4c16c2f640a4cd04b34bc57eae71cdf24a98983d78d82b396cac7822d8d9b7e371e3d059c68df01ea94a94ccd3cfebf25c1855eb04b479daf782a7b92cc5b33a9d0bdb509fa34fc0cecee495b24f13d86018ec95692dbee385ccbde053a5b548}
\pessHexLine{ac54a5e7d910ce79b9d855f23ad3c2642a4f6f68e736c9846984968986c89211ec0c9cd5cfa4b659cabd5693c047cace54be2e552179de33c24e54856a995855aa14a5951cbfc6b6557978303cea32167c05eab59d0a0e8773787c80ff7abd54ccd872240b69d9877376c25eaf2b11fec2de9daaa2188b426a59ced9f905eb8f60f13c60274f40f2c141d83f8c1e85fd51741884a380a4d8cf941279395f855e}
\pessHexLine{ff2808fb5e260825998bfbc82c592bb5c7d851f8f8207c3424d9ade0cb61e8cd1b79a3fb5f1d85fd6158c2df97c3203a7491a0e41e51de7fc713289c3b556f144375a0214f30d22338b6d2d396486b2cf1348bb423b471e9290ba47877cb96ef25521f87cb7078f9f8f0c0997e39f48b4642ed2043ffc82f4148c1b32dde203aa6a01073047f3260f7dca38862308a5c4488e6be078167b5611fe8f03344f6e3}
\pessHexLine{207c1921c3e3003eac671a860bdc4c3cfd6394b88830aed1a380be20ef22b26008e0cd03f60c3100b2142087417e1aa66654f0040bce29070e3ccf71416a88a8151a125fbe873a582abde871adf9da0c1ca02036c91c964c3d03f861cfcf60054542597128b794a5928a94ebb55b68d0ac87b883ba5291a81418096b06a4da54b9b40f0ba1e76055a2b1648915f75f094a0eb03ce753919bb837ce386505aeca}
\pessHexLine{b202dc2cb859b08aaf73c5c197442bc00b83900cd5aa25f808d048062712280edf000ac0b2daf2698e48bb9590ec0366dbf53ffef90bfbb014729e41e84ed808f0dd11fb1c30f6843d85df25f30c9dd45c1a4c15e08997c693544b520d29a36435712ecab9cd3c3145a2e6a984f6d0d04e91d642571bdeb8e00b81ba40764aa25330909700d9f8a582de22522f4234da33ea516b4f7e0f4e9cc663612dc4932c}
\pessHexLine{14f1617ce85727a4372e545ae7b57925d8fbdd25ec4bebad850a17dea390f80ad0d311b5230e3ba417484a21250c44b0bf3451a44ce0d75664894f93d79825ac7f1acf726ecf725ec66e016c475b87017c34558a1986358a1c9044a2150c2203329152feadd22988cce224530afa401ac406d23dea2eee0937a43f7474e8d6028eaed9e34a37adfcb654ce25e4cabb0b3c972a887617dc69554dcd3745f39a92}
\pessHexLine{3063fd3ded349ed6127a8cdf09b14c21f04b8af1b0818e958164a8587f067d75c59e7cc3563eab0027c0d0ba88fa580eaf206e302cac5f089a02a0abc06fcfd902cc8be83476958628023e2b2d0a571c1337a64cdcb8f1676ac4990b1a61c5d3bc7e76fddbbf5a380f587f2a495ec3043e50c077d84e4860b772512bf2dc6c2f250bd9f0724ad3c833945e62b24cd75f5eb40a896a873846e2b6be5b3ad7ffeb}
\pessHexLine{febf5af7c8f5f6d6e1e0ed7d8683b75f3a1cd05153acee311834369291b74e07c09971b021c3923984f4a7e47bc56d0c03eb2417934a2de1ec2650566b0cb04c45d0ee21d31355cef5533da7026e4a1213875a33216751c115245fb3771d9609af606c4e2fe09202825a9150252c033346aec258dad99d0d966630baf89aa942cc79bb056a88a94f6c5103b567cb7384870d326cf612268061b0154300ee5bcd}
\pessHexLine{4b03ee23a8ecace2568c107ed212c936e6665040d1564400be973e18b0d48d84714aba2e2c4dc77c3545d867d7bfffb1bcfef8b7c164a0e1e3faf77f7b9d54ef938a6bb882c13066eeaa75f6be09c95253612f21162edb416eec9cc793afcb195e57963285c37deb6be16b36273fdb84c89d10d70340926d72096eae1829f731433058ea6693c64dba3d88684878d6518f02789aa200fcd008eb9828c3566f21}
\pessHexLine{090477ee6f31cdaa13985eeb0a0a32a3e647282d6d26cb6633d5e033ea4bfd37ae2f4113c96af8f3cd934da767d7bffe0184bbbbbbef2c5b13c39b4d071aba213f1c7732ced941d1ea832ff1100294d501a1146349c64b986e27b49d8022db058a8c80221c03545016d98dd89cc3688c21be63e746fa276008795c81b953dfa8c870d8c735f26c82df26ee01c0f97d23a589ef82c8259c14cce490557ec90e9c}
\pessHexLine{c503923ac8cc457b5057d71fffdeaa712706b8f4a38e6599333dcb832ee7c74f70ea2dce0a10153a903b98ce6153af822bbac65c75cda9d270c1d776dd6c4d2b27f8847df60ce7c68c6a2b071caec03c38a1db52d98e6d9b8c056b0357143b48d4292faa8e1b014fab8b6e2a1df944c85c07c922451d24f31d04be3b1327b4a93d6e721b6e3d8ddf5f3c8392126bf7c5614bb61f1bcb8e1814022d9e4afcecc6}
\pessHexLine{190571057ca4a413bf3f193c6b072fb7c2d7201cf4d54e17891c864150a1c5f61f876061b85564d86f33d7761b099f8c72e106dd661af13db3d3e4d03ede7608ec726d83b960b5c14b2eec69c54dbbc26ef6bdfb88f31dd0e57eb2076fe9692cc6096d92f0aa33a43543c10d031a718912b3195868385ef8cd297dbdc7fee89002b8e8a48f6f545b9216cd5436adf1edf2148c738dccbf36b96eb67d0afea85f}
\pessHexLine{9082cfb52b1c836580c369d278b8686ae605c85bdc04ffa4d8d32a5da71bbbf0ec45cba418a4491723c1a29f40cbca6c3206ee65d4517d41a1703745df3d21b722ff7a43a6f701179b3edddfd7e987de755f7b13f133cd13f80a13b4282c5608c3ddfb0ee8f077ace64437ab3bc31c9880336ac74007e797ee892be8841aa72ee0c531c215b458c105cf79d89d36364eb831d04eec52e1240cc3443e032d8e0d}
\pessHexLine{096e42f647d59991d1a78d83b99affe4ae645a34d0f8ed4a24353d07c3ea1005a9991707fd1a476ee7595bc3dcb459b47d6d7ff2cdeea5ddf5b3f6c1ef36809da05cecd9d0a74e21df45172549f1cc5d824f3697d7a8bdb146439ad9fcd4b67752db99df7072cba0bf0c3b07b01bf4db33c91bb42fa39a58cd7230f738ecb7294131a6d74e4a8eadf74f9f675b49856f1e4db0ef7aff7093d3be27558abb7fa2}
\pessHexLine{15ba80dacd27286d92881cc07febaeb9bf88d0134acf5beb074e32ef4cde30049249163b111dfdfe191ac6f5e3a033e4779b406306dc029b06b0ef5048075c1e830d64fe2f3c94ddacb8fb3c936dbf90e119352ffdeedd3fad226ba37b3fd4c3d9f6f60cd038250f68021ef81175d0cc6c831643066d820f160d8fcc2f7a3db8887ef2bfedfe03504b0304140000000800000021004d16775a140b00001d1f00}
\pessHexLine{001f000000486973746f726963616c2f496e746567657244656e736552756e2e6c65616e9d594b6fdcc811becfafe89c425ae3b1a52c72b02307b2bd8e167112c1f2cd90080ed933ec355fee26a599710c2c8245e05c032439051b200192fc82cd7973cf8fd02fc957d5dd1c7266f4b0014143f6a3baeaab6717555157ba11c7ca349556499c4fbe2a1b3997fa58c669ae4af95c96468ed46dcb7e159bb7c62f}
\pessHexLine{3bf9f2f4747294cfb1b4c98a6715468d6a54558e460feeff481c89992a552345d53675db883cbe14b34a8b269322a5e384b2c485a9f20ba927e2ab4698242e0d2f3319ce186999c744d28c45a39534e2421935cda598e655f25618b5c2585ca622c964f2168f49d3c6b9009554a5310e2f88e389789dc951a35b29e42291c6882a495a8d9f325f820de6c9b4094fd5baaa661371ffc1a88c0b69ea3891565487}
\pessHexLine{0543f5aa2d47552d4bc16f4f957be8d07809614f74358da72a079a2a7956958daef28d65afe4d73221f9b05815f238369925bb81fbd3369dcb6673f475a62560ca53b14b9b5b34e20620194bff445d54cd9115f895342a6de58bb85040038c265a368e06097ec2803c57cc68ac97e224aea57eaa7493a5f172c0ef29308606b41c8de2e954cb0bac555a04857824aebefd53281e1d8a170a841b11e05714a1f8}
\pessHexLine{ef5f364646a99c895f54552a824b837d2f819fdd1cacf0ca042fcd2497e5bcc998e26ab22faefef037fc1e88ab8fff1417710e4d630d6186c9c38d810332d0fb205cca58b38578f39955795e5dca544c9722a94a58a521e534155b0874365725995755e9144f0d8caf9a614e198c69c95643ec33b9ddfc930b91d0f40beec56f6ad67fb02dd748083523feddd86137cb52428eeb26f6818607a3264dff522e41}
\pessHexLine{9bb118be1f9060254e12f0c2428a6097c34fbc631b11118df11d161d84202a739850599530875aab0bf2471c07a00a8b5064aab64cef82d3fbc5071164aac184c596b83f649617c08a05609bc1f8826c62bac4585bcec83bec8eb81120805153e720d4bd9672d18839ed3d7cc274aa6913c312afbefb57968f333d2ee558bebbfaeedf4496d6f1a2243650bea520445cd7709d9db090794509ec4ab1295923e4}
\pessHexLine{4d3f7c8ff855d4b17843a24faad98b32c2dc99688d2ae7701a5944aa44e804915a8b2c0f3f6b9beeb6c905c223e4bd0b19f9ce4373f8845ca1d1716a23c0f5ba24fbb955957c78904149d66f3f7e14965b4083f5d992270eb6264a697758d37664e43b0cde62e1e464c1da68c28932a7c4aa37124241bce105e30176225b6c0e2cad319cad31206f074a7297192b1ff518059e3855f332dc80c4ba7a8ed004bb}
\pessHexLine{cb892fd68896b0d384ce00e149aaab5aa8d0fbf92c866b615700af132bb1b7c77bc1dd7cfd166e6bca721a211eaa9dfca69ee3f7038e3f38a5b1ff4de33c2e1399be969825d69af82d72792852eb8fab21e08143078f0a735bf0f7bcad1e6725019c49e76dfda35cacb01e47603152ddf16e50bb410bd7cdb0ea4d30b3f8428aaf2b70f348e47b7bfa900072dbe894086e4ef031f1c944f82d20433b1cb93dbd}
\pessHexLine{1d965958e76f5c7358a7b3b38eacf73c38db5c1fe9b9e82d61aefc71b049112c9c1185ce9716fed07c9d41c4626f8f64872b759ed4e1ee83d6305cd84c70239f63b8051b5b7faa43d54b91cb8e5fd3de915f3e5cf46a0e17502746e62893647a0a4a64524eae501cde694b0e206e5ea13b1b71d8f42120ecbd587e93c302a435f20d6fce1694f138c4f602e225a5438ac9f8c9eab07b441408666d2924c557c4}
\pessHexLine{b680d174069690d5e711ca8dac113274c1ae330c488078fd6b64b020207099f204111ab937582f0b7ef8fe4e62872293dd7647af0c2766591421cee682068512a008ca2ea26dc40e0e61560654fdafe2720e916c8d5eaeab9abd7df83fe6538a003f1724bff25937b826ae4c10ac701ea51fc5b4106ac2c95451c025022b4e50bba20deda488331af9f0877a8d7457cd2259d4cd4df20476c12327389d7b4885}
\pessHexLine{8cb7d2ab8fdf0835169fc0336fef2c4cd16d800314bb48d6c5990e9d48be8b684ba46633ca3d9621e54026afed80566420b62091d707e85d4c894bdc42b0f9b75ca511927a96f3bb0de55e39cc64424c0e32081b772464e732ce63e4d856b5ac26f68333aeb7d6ebde643c92ec485104b80bf6ef9d7e3e88f703fde07dd5d5833d0dadf38faf05573bf24c348ed6051da32917f86fc82e06f033399b7086bb33}
\pessHexLine{b7b92fa55bdfa9ebdd5634208908aeacbb1cbd667bbcd1ad3ed7d23a9b77b9fe7a4ba72a856e5ebbddd5d97bff00dcb5feb1c9c220d175569d91356e52e5ed83d458a832ca25fe660dd2ea7af78f6952a16078492ad097c36c44a78f692b90e7ad01522c34308fc3b38e464a24189ed644535281f11cef6351da335a16f1ecb125311a01c4a42a9017636a3738853dbd09481b5d30e6d45adac2f5367c3972c6}
\pessHexLine{ba302e57aca1c666ab3dfbe2e8a3089ce57173027be0d09cea9802dfcda1d9c4459d4bd3c31d4f88f513eaa078809ec5f50e2ec1e38e4188db751ffae3cc12aa01d9b8cbe08dc67d702fd87ff810fff6b2d8642f2b730d87e1bddde8759e645b563746f466533338ff7f7f876f054fad6137046d47c8c2ca2b376c81246cb44272f9a4d304f584024fdf9ee8b453a8053cdb92f44951dcca164e694b35ab3477}
\pessHexLine{9ba2f0babdccab5db2431228b1cd9b4f122520bfde2948402d3f93f5cecf26fbe1806b5c59d6f733941eb8a04df65d3ef7693cb40d9ad3067536b204f55e664a8321dfdea37560c77616c7c8a649dea6549fd9e6622375418c342a71e941cba6d5a5edea6d4300d86e3053abb86bfa345e83d45ce3ecbb4e47ebe4da255351b75a323997aafab997032ddf57c834376b15a668332d84d14ba652c435ff5a73f4}
\pessHexLine{aa089c4edd3b0fac1dd29a74971f20bc6fc35c6f02bb1a6f4149a30181c724279792eb552f1a2eea0f7dfa18b6a46eedcf756924c9b8c0e9b2f9baa743c7c234ca55bfa1c36fdcb468851cd42edc28680f5d3980bfc8f6349057d3c7be31b2e21462eb13a7a831e6cf6cfd6d1781d0d59fff33a852a43fb43bd2deac9ee5b131dc459f2e9f0d3a28b4c6568020dfdbc1fcfb17d672544397525f481399b6e6b6}
\pessHexLine{3b5284c323e47222ea88589224dd902cac24b2ca89565257bdb50b5ba7f4eb9b9aea9be48e058e47854f74fedb553ab5c8927ef14d361acd70e100b4e2fd9138a6b8b2ace507f106f9b1c193383a5b3f1fe3f9b94c544a7efae53bccd97b027d47b03e794c218f4291b8fafd1f7d23f50883d5db6e14979fdadd9f2ea45633c5199a8aaa6c2cb02ee3552093f9ce04f6274884be616d6b56f76d80666a99dab6}
\pessHexLine{3d7fd100098c855cd474abb61c94bf7d8476e5b04452ececc3af02a794ac11cda87768a2a22a2b7f1447f88c23fc80632fdaba45109333770c0dd838c40f93be96dcfa1e4c4597a312c9450da9c75b1f3a26645f6ef2a523cd0f305d289d2e9b56757c3315fbfc8c93c965ec9580dc91af2f538a283d56c4cf1e3f710e395d17753362306e1a0a8c708bc2b51e0742ae83c73520ecdf8ff84e325b7771e8f0c1}
\pessHexLine{221fd238409386f7ef77d8918d712c81a6626d237daf9a74a78e37d91c5b0bf27e30b65eeedeceba3b8369a75412db1faa6debea9206eccfacb9fadd37b8eaef62962e8dd406b4b75508c546176d047c8fc97521df7a8c4dba40e5e07c1df8cf0f188a9f7e718eeaede05e893a0c4f07e7e5bd5d5fa126ee831be51ca66924cc20dd260a5ae753feccf55435c8523bcff982cf096e39e8fcc0fb6d70f0e8eadb}
\pessHexLine{bf860f7eb2e19f3e676d7e29c084cf27bdf6373901e5030f1b2e0925aaaea86c8badd07f97fcddbf4cd6ba9a8ee94e19b9904b4543e4be724675ace382ca19e3eb29ab120b622fc41319dfc21906da9b6b03ce1fdbe541d8cb11196e621b6cafc6885bd407f40d71c7bb5be81cef738b4171e80ba6ee1bcd5a41cc7d179a307bd64b43c3bedb4a640b912da9bb866435a2b6d0ceefb8ff07504b030414000000}
\pessHexLine{080000002100a07eb56e2d050000860c000021000000486973746f726963616c2f496e746567657244656e736553657475702e6c65616e85564d6fe33610bdfb574c6f92edd52646162802b887cd6eb1058236b093d3c22bd0122d11914895a4e2758bde7a688f3df41f14687fd7fe923e521f961d3beb8ba4e1cce3cc9b37a44559296de98330566991b022fa415a9e71fd8e4bc3bf6742dfa9622755295831}
\pessHexLine{12e79c17b55c70a36a9d70b34c729ed6053fef7da745c9174c3e9ad1e8f5ab6fe83d8391d6aa96294f8969cd7686364a132b0ada086dec6bc3132553aa5c2425b912d828a2b7cae6adff286192d61c1ebc621a306b0e044ea9665b2133627247966553123229ead4999424461680aab611bd7a3d92ace4a66209a7bbf7cbe501114b6eeb6aa42a2ee9981fd4ded93e70961642f2b7759a717b6cbdcf3537b92a}
\pessHexLine{d2039c217574a364a2b9e5ef446285924cefc893f58199fc46193b32dcc6aa726bc43f574a726905739f91edd0e9f26276e5887d45f75b4546fc026006f22cbe0428fecc3b223532c35a92a8b2f204e520176db0f030823f398ec14bca3764b92e29c8e99abefcfe7748d7f31151f0ac9f514b3f3c23744919bc69968ada501e8661349b7c250c0de57a09ad70ca8f435194cb046572fd045fd925136c0d5e6f}
\pessHexLine{a1b341725ffef88b04ccf72c23495b33f51588e8093af6381b964097f4ebc239ed2a3efe8d3edea8b25cf25268a78fc5aad963d1221668e92d5ea9649f6fd140e96ab99d5c86e3e06a1c04571763ff35b9bc8065f6e9dbcbd6f069164ede8493abb06d0a4876ad68759ee44c67e0dbe91d0245ce8e08109208c38ba6274aa75c775d1b554a15866a038355646b2dbd5395ef8c9b3232acac0a2c6a472d3a0e27}
\pessHexLine{1fe8dee1c92ce57e2477beb908c59c94d4a09e2735b0f81c6a1fc28deeb9715a71fcc263483738033d0d69378e34f49795c6af9125e1176fa2bb792779af0628016900c9b5e95841de1886e8ecbf3edac52f4ec70f64e4a39e6120a1f50e283983927297b85ff9f2e73f5b13155c663858e013fcc82c3e63b5890b1b9b3a49e027ccad0d230b7ac15729640c87826f2c4551d843724082c2c8b2c73687b0c59d}
\pessHexLine{3719f90c306565451f1dcbed6aec02a60e95ffdca0e6620554c844669c4e567b7a9f73f4cd29ee29fc1a79a7914f4102aea925e7ab512f2a7fa6bf24aa1c44d09e72f0df4f57a7a06edebd729c433bb8723cfbb4f607ed5b619db0ba9e9e9a53675b3adb614cbb0244dfed9747b8efadabe112997840a7109cc34e0495da82db98023436c5fca6bcd7036749fe6c40687f24f9c2708c20131c14e3655f4c93a0}
\pessHexLine{176373763993874c1d5a8eb875a192478f3950ee39e1eee30b51b6009eac5474923ed034eae9b49e17e13e7a2b6c2e640b301b1f37628fd6826991e5dd84b4108f526dbd7370745146feb88a8dbb730197d345bb1d6e817d3848a7e0a157967ac4ebc3fcc4bd03b5ff879573574b2b33f77be1667ac0debe49b37180268d97e1a04544acaa70569f886f128ffd6dea403c2b0741ae53655d38929ac7c61e8236}
\pessHexLine{3c3d907a440e07002826e9938f5b0d9dd730929ebc690f9e0cffa7327d141c1fd4d4339d75823a4a93de601606cea93f019444d21fc1d16ab024d157a6c145bb9cadf68d640ede751393f3938e842c486f865a5b1f3be8bd437b2ec69378728512e2d1a9ddd8743dcdcdaa1bc67b87f7bdc01d66235397ae243c2830d7f3d65a4bf1044d65d7f30dfeddc583b1a5f977c3398593f310f0c1829f72d10fbdbbce}
\pessHexLine{afe9d9784edcd9818e74acb2347529b84733252f4d205d8e3a61dcf75a18f03e280b1d3676da1a12a6d3d895e50c167f771acb46c8a934aea1b86ef058f5e8c151c39bd46257549b0e420ef76e0ee6291ed3dbe972da01306314c430e2b80acefcb1fe1f504b030414000000080000002100a125491b5d050000620c000020000000486973746f726963616c2f496e746567657244726177436f756e742e6c65}
\pessHexLine{616e9556cd6edc3610beeb29a6a74aeb8dec150c1f6c6f8334099002491124452e412c70256a4587221592da5d073d16417b2b0a143de652a0ed13f4debe899fa433a456fb53bb4e0fb656a399e137dffc5134ad360e9e08ebb4110593e957caf139378fb8b2fc45a72211349e31574b314b1fc8399f19963ed7f24ae946a0c5e305fe7bc42b1b4587f73e8387ba693bc7c1d51c2c6b5ac9a1d09d725019dd78}
\pessHexLine{e942583143f15b7e3586a570353005229c0bf65dc70c8f8cd60e665750725b70550a35879950cca044cc85b3293c90121a51b61a2d7b2b8b8e4a3cad699911562b7c4757da94c11285ae6eb813c599c7e14c47d8a4443c5af528051acd2cdfe04541a14b9ec2bdc348b186db96151c9e3f7ef972e0cab0e543328e74cb15ec31b87e7fc2592985e2dfd408b4d6b244a65461b8e35e735fedcbae9c73071b9ea3}
\pessHexLine{a8e415185ee1c717c44ebc8253b8feeee7243ce0fac34f3bcfbf7fa14704f02d1c8d416a987e01b1d4e349e2659707935e8aaf00120f433ae1748ac283ece272902abe7224de3e7b0597108b8a2c46f877fdc3af2ba25479175c62385227de434ce6e964ec1fd9c1491245a8a80d6fc072668a9ae2b824207d3008718975708aa28b8c1ca3a86b5b2f5a9dc7015c729161d8e1803d5878703a99ae52fb0ecbf6}
\pessHexLine{fafbdf6e54c8a627232480c29a5da11ba1caae7054059730e78a1b26c57b2a3ac44515ea197bcfcd4097c5be00ade415bc6ef532a74f6f8039f048bd065fb102017cfc5df29c2927ec55d340fc3573290a08dce769063ed66410eb2a972eb75d510411a9a18434bde324199b4a5e7ffcc3e3f17a9720ea1b406d627e133eb55238ffcba773ae75b9b602d033c78422acf5b840ef440b7a5d730d313622f9665b}
\pessHexLine{11bb2506dc59e2889c25bd2bb85199908e29a0a69364e97fb3b2cc99b5ba58fb0921f68e06faea313ad40d9fb310771fc18cdd1d00262f14d31d0120e7c8bcd22e9f73727c0786a83562c1c288f3855c72e9588e132dc606d834a51b3a1dc558c97176d160e10e4547cdf58cdee2ec944c2e9a5ef88a8486613d3e642d2894d66cc1a15ea0d3a3f357c101943eddaf5f8dd79a6fcea0d55638b1108efc77aaa2}
\pessHexLine{c3071828626d8bf1376c8568f1f5af3f7b495c70211f89058a735155f4c05479de362e13ec9badd2ee6b96528aeca11a5a550ef27dab4f38a75eac5d0735143bc3707ee7436bfcfb18341aaafe96c4de62eb13b10793a885f34d2a92306f9999770d6d839dd44e71ce297213cfa42ede527e93d14ebad17dbc2bc089b5197d6bb7b915eff7cb261ece24b39434b0788e47cdd6bc0af5e06b0791108d46cc6bf7}
\pessHexLine{ff2125a9273a4c52a28b184477e1415c0dc5ed5d64c9faf419c3298f68e30d65e8ef229b2204049bf4556a96f0fafac38fe40fd330defcc46a3598a35c55e891b4c8a19fa1346d43898521880410244f55dd03cef93b183ea2c7902dbfc2794984aeb7c9d2e2cfa778bfd95e95613522c2bee11a02bbb4582b6aee873d093dbd0399bd7045c2ed04f5727f5fa1aeddde352b0f0f8e7a1d8546d8abda90627634}
\pessHexLine{8a7102623aec536d2d42c0f36dd70493d8b0527496dabf4e4654aea3381bc558020925201e5c1dd2c1e90477b9ff911d4c504d1d90e2c1c9f156c5f5d4e4b6e5c57ff1132a614da44254b44e4bbce258ff1656eaeef70cb040e16484791f482400931ecd8ef0e4786700ee13ba9d854d95fb460edd925b2e2b58ad3f776db8171ce1aa0a7c6f8fd85059644d1b3a47c2c7eb1171d6d758dd17148def4f1d6994}
\pessHexLine{83cdce590c3ba7bfd16c323f6c9e048146eb2b1419ddcfc7f7f3b0d1703a163553b87bf2c3f8c6024a28c3d3fccc47b3a0cea9e48ee16d66d9cd19c074f5ce8a703d084cd38572b519385b46db490a8d98a6ded02fc528c22bfa2d57e27f00504b0304140000000800000021007d8da9ad4a040000470b00001f000000486973746f726963616c2f496e746567657246616972426974732e6c65616ea556cd6e}
\pessHexLine{e44410befb298a9b1d66bd1b8e0b4124c02a1c585624b715b27aec9eb833ee1fbadbe399cdaec40121b822c1752f48c01bf03cf3245475db63cf2461b3225264bbbbbaeafbbefae911d268ebe15c38afad2859937fa53cbfe2f61913f6827fdf7255f22479fce803f89aad856c25a856ceb905bd8005dac05c7807962c9de715b046ab2b606a037ccdcbd60badc894c14228e17962995a82b1faca3299c32984}
\pessHexLine{6f09ade30e9807a99d476fd7bca4939f339322a6c665e045b9e4decd80b3b2468f49272a5f83cc9d78c573b8ac391e2b5beb28201ed19da30734cc23588c728501bc868a1bae2a40238f472acbba1c1e3d4e1493dc19567278f1e5c5c5548417116ba2f11c7cc195e3a7cd156ae56bf9ed803359312bd8bce170730a67f0142e3786bf49928aa348a44fdae1e2f6c7df327cdc54f1fd0d6c7ffa157af7a84435}
\pessHexLine{7c9b04e03514b3dc720f059c7c0a97b6e5bbc52858018aaf3d6d460960fbcb1fd0c1f6e73ff1ff0710b310b7833498892c82c164a1a610457d2824dcb885e8c9bd70a6c98318e768c0f8219ea2bf670265f479abc42a772de259b40a049dee01c6730376048fc9d2964bda2fe6bac50cf61c76c28e1c52836f131219a43599f58a18641c70ecc53241c0ea28bd8dffa8c3132730dfe029a1aa36ece2810e6b20}
\pessHexLine{c840aa207627a48197d1eb7761e3b35e1da31d6a19d9d4681ac2973515652f0d068fc92ba80bea2e5854c1a356cd66ea16c076f0f239f3285d5916b26d66f4c1aaaa28b59490564745160df99a951e86dd8617f88094bef1147dc7c782925a77f9312ad5a706b3821b10f312328ec00509997fb49f1152b598a32e94013ee4e3ce2c2c70e574afc4ce806701695a9bbd0ca535195325b35d25e314c9b2d12a0d}
\pessHexLine{4117219fefca0e2306510d74cce2fa989b3133bdd1f6ed5fb5c98f67bbbaecd99bc07efbf6ef03fe9219c383020fe37f460cf74b7247abf7f51ec4bc152bc19a07b1ba83d43d9caa56ca0ddc8c8442131d53a5227a465cf0b91ca7c840201e64b0bc0bff72c4ff8a5b7d089f4a1a6d0e4077017328c3fa3650c382f2cbffd4beb6b85421f86576c0e4a0f2e26c18b8906f4380ec48a6662b8ea09972e1ee4caf}
\pessHexLine{51c55e84905471728d6fab3d080257cec738aba95e356c7fff272c510094608e77e0f5c73dff738cd8aa856e1008abf003cb0307c22e7e32b4f9d88886dab99faa41b4493e917a9e1fb62f5692dddc5fbde93726e40ef35dbd43bd493dece9182398ff5313e3e48c0a1cf20d5b427974a0e38065f4a3420fcec995d28a8fa5258665a7259fce8843bd0e0bce0ab4c7ce18af1cba4ce3e8ec0b811af029b8fc39}
\pessHexLine{4694c66ffaf6778737ec30fe8271c96cb5bb0eb2fefe8b63703d1983ebbd3118d1b8d0f20b92173d52d38c3d13dc14b71b6785179db6fb7997bb528e0c9e7c22a7590d24e892c08410137a4383fb49c9f7e6d3a38a336c19293da06262e622d55b65339925b370a9adfbf957c42ef14c343ba5885e5e6ae5d08a36b2381ce967e37d3f0eff05504b030414000000080000002100cfa11c4a270c000099200000}
\pessHexLine{26000000486973746f726963616c2f496e746567657246616972436f6d706f736974696f6e2e6c65616ebd59cb6e1cc715ddcf57dcacd24db6da166d6741696c88320519a42dca92222304d5e8e9a96137d8afe90767868c802c0c43d90501925de08d8124403659256b7f403e825f92736f55f5f40c8734e500110470baea56ddd7b98faa4ab2b2a81a7a9ad44d51255198fa5fe48d3a55d59330a99e55c969}
\pessHexLine{9287e920b989ea59350641b57876aeaa5885e39b299fb761deb4d98b2856e3365583c107f77e418f0b90d78a428a8aba51632ae345cdab282d66f7d43c52754d6aaea2b6498a9cc27c7c8d70acf25a0d3a9adaa3b64ef2532af274414dac28c9cbb6a15115e6510cea28a9ed56e7f8394a1545f848c661a368126649baf0072fb16ec29a5359a9528136a94548f0aacec32639c7aa38ac4e415654c2a6566558}
\pessHexLine{f11e8531c98097f210d87954c730cbbd4aa561a7c92c6972d60fbbc27a22555540090cfa74ef83411e66aa2ec348d1d1fe8b177dbf68b325bcd3a08078f47431aa92f17e672843fba2a9daa8692bd50d64619a1ea561be32f075db7d3f850f5348f032ae14444ec7eb137bedf854359aeb06a4d0e7ec8ebd24d73f1ea5a74041136787e1cc9283dbd7aa2eda0aceb563bfd69e7822e65f1b7c9d8c9bb8d61c0d}
\pessHexLine{885ee509cc9ebd2852188e8e8a74911759029ce6451ec1366d13b25f6b152d4df4380d6b41cc60507766398a43a0eff211edd2cb45a9ded2f193246ff08b1e9dd0f1e700cb9877da9ff2b753828c15719e9562e547ae4bce018d307cf5ed9f5c9ac5aa520312c0626ce98ee502ccc2c50cc85d21f3cdd7904a4ccd8aeacc4ebcc6efbda2054e9c83ddab6fffc24ba75a7de6f7ee77147be408695b870062ecfa}
\pessHexLine{61c4c8dc4b9afaeaf73f8c40f4d7750a31ccd7f0653dfc70d047181b62701e5689580e16d9bb934dbab9bdb5b9bd93de6e254daf99ee2d5d1ed0536bbcb783c1584d88e3634ece1106b56b4a827d5dba3c3464e4c4f87500f50edd1ed121ef338485aebeffdb91cf2a7b47c6b4de04e86e69f829b6f5c5c02dcc806c5093335ac0d6305a9015e3200aeb0626c24263e6abefffaea59a2473641ce7020c3bf1b1}
\pessHexLine{d8badd8ae19480142b79e1d2873d813a1cf86153642b64c727f48a5de3abac6c16de2a6560b0e1fba243c03a588929554135493d70a06e12bcbe0a1bff42554500b3071e28a044a7077246b3c1b8cea4a7185d7df747fbb1d7d32d0b4b96b9a4894b07d7aced63ba848d261e04ac6674bcd444cf185d3aaf9c78da199bac5da448fe9be47cde8d4c19393de99080732dde944372fba92b22c25c90b25248e5aa}
\pessHexLine{27ace600719f6ba85c93d912ac4bed3defc4ff2cc07f9699e8c77f518db217ea9273cc2e602c05e1787c628ad186ad675d7c6ba98c30c441e1747b20a1e5ea9402970c789fcb1fcd15a15715143306a80239f269cc5525665d5bef5c8b878c336a4264640cc6a557951866db7496a7769d6aea555343f5bca33a172acd46b1e98d31a18e8f62d1a60dc2ece1834fc5189bace9294f839dbdf5aab65f1afa908c}
\pessHexLine{d942bee989c681a9af1b70f07a3df24a8c6d1ff47d9eaa463a059008179eb88c6c097856d63cf0faed2674d88a8fd8e41d96ce5f75b936be361d44cd5954c7e115563f4e38bdecdbbaaef86e9745978c4e48631468f7017fda1c4c12580bf5b1b4f27122ab34ec8e45cce56a0b3a90210d3035399c2ed424859d84b3db4b865a1d9d55ba5c8990309b2ffd680cb3e644666e39f621253eacd5b45539eacbe5cb}
\pessHexLine{ae9c38f39a8b011a447a093952842da624efdc525c455f4785516caadffceaddbb79ed9904c0bbcc5d8d8f5da135135d07d2eb99fcda34a12c0b2728c2726687af54e5a74dbcb502a6241fb7d2491044e7f8c2d86f294f52b69436dc86343f09935414facf3f7787accdcf49f61db27a2bd7500410390e9bd3c84ecef1c9ae31efd6c192ee8109cc1ecc64bb13ef2e058435e6f697e66c842406b99859abef68}
\pessHexLine{cfcca5a4321b60dde671d03acc6141f1420cc6940bd222672a0b78dba09804f80d31e2858b7fbe7402c281ba4d756eaddb280ab2369578608ca3e3cb4edcc1808356f7310380b3a8b05d157208a07a2d33068692b6a64c822fd33ea6383c9714e1e8d960c4891944ae7fff0115993a0d07837034aad4b9ee6bc94183bb6cfc743104289d59876d9ef0686611056e59383f44239a0bd43151b7995f27176a6daa}
\pessHexLine{8f5ed3090b4f6eb3d13bfb55cb84b3da65093ab10ed9d4b96e84d6859adaa1e3afd46fe05b9aa2994da95a1575fa70e78d936e6f57ae059215666514d26a0d523330cc50351cfbb55d991f08a79dad919c16b821a5dc5deec78caed1bb6f761eee7cf2abad9d37f916285696bed911968e0d7c16c89b3f9cba3718ec4b15d6e8b2c66c339f51c8da4ead7b3bd15d1911a8b3b86f4669119d51beaa3022f7900d}
\pessHexLine{cdf92c959274d9733ef259885f68838d63c5d04ecc6785a66870220ab7efc3b250df91a32ac635846493b56c25fb73d20841eee4dbf7ddadcfd7cb9a24cca13d241df20a7ba8f6c32aa39b30e3e4bbc39cf3281a32f4298eb0f4bb0cede8b32f73660eace067818943dd9020e6b89ef01f9cf6e206c16a16050630a1eb4abae4ca18511ce143220bd3125d86ba2ed1e784428100b344237635a83aa2300f642c}
\pessHexLine{2458d36c67d28db6a44e21c5e4494e913f532c139bad970b039ed4dd3e7b1983fddebfcd277cc2d5c167e2dc35958639ff24a9eb4b4b1d9862c767690d8ec39f038f1846a28f7638c0f88b33891ccf6156138605974a8e7409f43b214a841244b115c12246e2700eb7afc1aae4af2c3c539ad299a1ea15b3a038e36f59660803f03379a4f4cfd4c29ff24a940efda58becb9f273f54b5d3878d15c5cfb650194}
\pessHexLine{86dd65c197617d56732542aab55b49a948e4b8561a9fa2dca080fde05a0152de0aa5ba61611d1bb35dedb66495211b57457903990627e7410ef8a11652e0c37b077c72c9c7816ce0fb83951639f52640888712a9c6a655dea81da6db08ed7ec97de6fc56f568d580e693d9acc4d186740ce6d0e2eacfffa63835a02d79deaec31e58674c7c2dcd2f57f77919c17bdd9649ba3da79b6520b5abb8d9dca56bc97d}
\pessHexLine{d899dd14dcfe81a91fafdae4b69f4467705a3daa4ea9dfdea495655697a928f6fe95c8025f37dedc4f3f30a9a52f0c83c0e6006c1da82992c8a4d11fc884f2e1fbee124a855805016a8dc47587adcf9ed3e23a6c22b65a7783aae1f21899043d4154946a25568d1f56d077917a172383ba958b3c7bafe697e002d48d930c9981af4501fd2ec4c4fb22128bb664c0511327cb53750c785e5be7eada37b4c90745}
\pessHexLine{e022fdc94c4917a32e5976593c2d6c931827aba93442f7f6b333e9fb25cbb5cea17f992965937d21197343391e2d0273ec5ea66e7d9cea661a258750bbfd177c19cd577b3edf448f954df0fefd6153b54a44c77241532ce9e8d695c17998b64ad60b27d33033a86fd0c71b278dea901caf7fd727660be3225dd3967814708b21575a83e551d344080f9a5e019d3d5cabc7033d232d3c06118a2e5aaf0d5a739a}
\pessHexLine{e43386b69f734723ec50ecfe0f26d05dcd351be8a64f6c705df3bed64805dafb77616e98e5ded5777fe86ed2931cb3a21f48b55e27fd6396eed9f47d6400f8f625e94e6d2ebfaddca3274805548635a3302af8a29c0f5a72f5cdb995df2ca2b8a8910510deb547a302c935c9cf8b489e286a2a264c34d06123ef17e28d9ac66d25f70b1912da2489cc0b873ccec42a3ab3bb57aa69ab5c712ee04ac84f1a1cdb}
\pessHexLine{857d2af8ffc4f786d3c14d31fef1d60daf5abe7dd311caed5e3270ed55a823294b40d20b117b8775c79ddde5c9355255934c16a2e791deee485ae4236daee36f4e3a43981a0d1f6873c81a5f013e946fad9da474676b676db72b59dfec61cda7edf95efb5ce6efddf56aff70e5d9976cd7a14377a1504e9ae18479c86d9ad0ef9b3bb9e16d1ee5f70f73de940b900f3e92333f271f7e76b37b2cc9d800171efd}
\pessHexLine{f80fb32b02b16e1e03397c847a8c4a659e0ee94294b21b983e0ec912c58e2edce1876eb7e77eff1dc7b9050765f788b5cddedb76be61806917b89b7dd0bf48ecabc0ef42fb373d0af59ca6df87f6373f0eb92b878323febac5352bdd492d37cfbdde64c53b88934a2197f126ddd14fec83056bc74cc9aa1f77717bcd68b20e0946c70ed1586e89b8ab5cbbd8eddfe0f2ff95570749d9e6a22d588188b9bfd5ab}
\pessHexLine{1f20ad8774dcbd60acac33d00904182bcbaea363c346cb9b7c7b38d7b7b3b139aeda9e69f950e52021cfe8ae192b8056014daa22d33059abd9ba16692f0486256a14f773a6147686a563068fdc47cb0fbe88931fdfe83f45aecc8f099874777420438bcd65c3d53775fab6ee9677edff02504b030414000000080000002100ba3394c844080000e81c000023000000486973746f726963616c2f496e74656765}
\pessHexLine{72466169724578656375746f722e6c65616ed5594b6fdc4612becfafa8dcc88462e41cedd50233b68c2408e24056b00741207ac89e2123bec46e8e66ec18d838c162f7ba408e0b5f16d8ecdfd22fd9aaee26bbc97968ec6c02048625b21fd55f557df5682a2beaaa91f0792664d56431cbc32f4ac997bcb960e5cd6516df702926d9be45cf59d6ccb2432b2edaf2828baa6d622e2e1b16f36ee937e72f5f869f}
\pessHexLine{6fe64d96bce4b72d2f65c6f2c9e4d3938fe0799be727529d0db83ae705ce32995525540b6010b3bae609544d9295acd94083500145349b10ce57f86bd27016a7b8440d42c3056f565c002285b8228992c302b19fcc330992d53c80ac8cf316052e416605af5a29c2c9cb762e3436a86ade28080258c3a13ba02af30db085e40dc89443c199681b1c5790441bc79c272284934f27252bb8a8d1005a73c780e76b}
\pessHexLine{1eb768b6099e518233f14d532d1b5680e391a755299b2a77879e35ec0eb421b52404a9453de3a5e0b3cc3c4cf325ba46a6c557b87e38728916180d5df0ef786c45edf0e6a4ac4a32662bd93ce720dce54f732604d1603249f8c27aeaf5141ec3e5a6e66fe0ea79564a7c82e93578350e13aca90f5e550b7cbbffe9671f7ff51a01ee3c9b801d0899ac0aa8e1ea1a5ec7dd712f68ef193a4bbc994cd02155c38b}
\pessHexLine{fef4089d8a68f781b87ac6e32c215dce6f0f82421480239d4e351de7875af8594de70f4176e786e10e4c775573f3de66d98de02f286a56b565a2163fbeffe95f3e8159b4254470f667c879d42c8c47304c6b64464247cf769ba37b9e3940bc17b576868f8816383885fbbffd733035f37deda9398aa7891a5722848a20144cc6293ede21c5e07b4006711aae316668a97aff1e4455700c739cc068f735601d63}
\pessHexLine{c7a1e503e23898b5dd2ceeed453d7a1e127e780879ef03cfd5c187d3b11ad6f54a13878b0f2b3466e6e07d76adb5daabf4110a6b09dac498187b32f72ce16644bb52e9e4916fccb0e2d97c83629a3bb85272021b036448a32f616dcb4595273d037124aeca65038ff009a5f335265b1a640233b63638be5a93f3358be556508721a855d6e88aeb43a377c1f6db73c85bc3a60b572fc527ee86e75a0527ceccd5}
\pessHexLine{3baefbfb5f8105daa4ceba8d59b7ed206791b7fe84d6fdecf711df7be26b2643b4a38c589290e9b16e62b91a79e6ae1715997f64ef8ceacc6e4758136b576825d8c0497afbab2710a7ac5c7244796a31deffe3df9b2720b0b453bd3f814bac9cbc3763c36374ae50f514c5b72cd7276055a54a4d2d0056d70493ff9d5a87cf189d35f62058dd175923246e8b792dbb32dc0a55d5519cc01a0c09ca4fd08e4ca8}
\pessHexLine{698c59559f29c9a8e55e812ae7b9cdb6940eb0630049b66dbabaf894d57addc44dc51e4154e970bb8d0a092fcd15a1c85e6192c0b8f1e4c7e6cd0f0bd5d628575394a52aca768811312ba180d40f1f598213f42e16b634004f696686fbf036eae3b8b7ad966592095825a2db9260d3614866e9a4153028825184067b0c12e5ec8eb84974d0edd4d51e9da315cb5b6e798c1b237e1b558b88af6b44dfb3766190}
\pessHexLine{6db53d84d02c0e3e78f25a17244d58beb7768f3cf03ad1cf6f54d2e83abb29247b92c8d457f114056183d45befae359e0ac5356688d37eb57674042a91e22e9d348604d0693cd321acd5d0703db52bc32c673b95f76b9a066a5ba55507e168dde7b4e1f975cf4deace494533de93113356ab888a637d462213b143b541afd226a82ba18d93518429140ef70c9ec0add281135c4157b7822c0d0c485d816d151b}
\pessHexLine{d4319b40fff46454940ef67ebfda904e89c05b4e1fd7500febc47b195421c612f1803d757c3a35b7ab2cdea819d5d554476da6ea0e98233d9496518e93780c1273bed11351512511d534f0d05a82cb102589969accc7673dab070af7a4eeb714bc88da325bd1a043757267343fbe2b1ebb88ef75d2b869e8e666c03b070e09ef6d5f034d438aaeb57d99370a13df69d04602a9b7b05e7f20832e1f24860a99ab}
\pessHexLine{3d28bbc0b0c1a23a0d935c297bf5b9f4e8c0fc90a3ae1d36aaf09c364b9d0af7973d3fec6db1278e8d31dc76475b63a458df2b65dd126674d989d5f429c4fb1125b1f67c20238fe5e38c4ad48830ba9a2bc2c199da007014f186d54913efffce3c8deeb720da1192ffb8bca2cee585c9e62f688f537e46779ea9697de96e92061e0f5bc1b093c7945c3299adf8f98a97529c9de282ff803b8d591aa7e9b3e08e}
\pessHexLine{49f5b1e882b30427777da21961dafb3924b6add5401ff7ab486c34e88bcefdbb5fb0e804e6fffdbbff6eddcacdf1bfc30531e563e89c4617fd6d70a89649df4af870c6de0a9d9a4ea14464aae6926525299edebffd21c01f6fe9c78fa83bad461069f8c8dc6f90c21561aaadfb7ffd670f8094adf0946de12335965059050e06c5b8c953dbfba4a356f50791a94fc10d1aa7ad4935406ba325d96849365a3a36}
\pessHexLine{5a128117797587adb868734926f3f1c7677439eeaeb73dc5712e445295df0a1adeb9d7efd77ee6ef8c26eaaf344404859d8f4e03dfd2a64e76901aac3f5c07b8c2e028d89aba2c3c36720f1984e413232e357abebd0e947dac94e8936d096edc3a127e5496ba1e84d2c1183ebead1df163dcdf7ee08d604816cd888e23870a8496e36489d18dcaed6db7d28c8f829cab3aaf399374513e64a803dff376a78e9b}
\pessHexLine{e1e7e191f5c2ee54b8d995273a1edbcb3c5ab0d928cac1dea4bf7ff5760dd8bf7650125c7fde587fbee24d65ddb99dc75578b7718c7baccf6c60af020c3fd905f4689205f320b60971359a5e079be0959946d92468dc32ecd24d576a51e7995437bf5d31acdf7851cb4da05004ea30f385e1bb0afd73f4c5fb005f767cbd3777c65bf565b2fbd3854b222faef08e35fa6e79d37d8f842f15b62986dc8de912de}
\pessHexLine{fdc243fde7bf4d6052de222b33bc4a9b376cf902fb5d6b941507fd055d19fd80dfaabcd46fd9be012a88a9ca3dbc4ce8fffebfadfd0f504b03041400000008000000210056983528db050000430f00001f000000486973746f726963616c2f496e7465676572466169724d61696e2e6c65616e9d57dd6a1b4714bed7539cdeed4acac6564328a26a881d871492c6b50c3518478c7647dac1bb339b9959cb7208}
\pessHexLine{f42294f4b6d0cb929b425be853f451f424fd6676f563d9b29c601b8d66ce39f37d67ce9f455e286de98530566911b32cfa5e5a3ee6fa39137a5fe1d4082b946c884d82cfb834dc491f5cf2b8bc5bf61567a6d43cb9a7f833cd26fbaa9476b3c8b188cfb97daa359b361a0f1f7c45c729a7229d1a2744935465fc81904569299d0eb54888cfaf6d9390715626428e49697c303da504379a06930959d899287d4e}
\pessHexLine{6a4489889d8613d03c56171c0b25bd885fa71ed6141bcc52a15552c6dcb863583213ae238fcaf082696639e53c77d239e432c8c58ee1fcbec400167e13712192121486e568c4b589e8c1c386643937058b391d1ef4fbab2ff58a09d9500597f4c2d35c3897fcf3ec897af1341bc37f36cd5fb209d5fa7dabcbd8e259e61b3f296dec3e33fca8ac8dde1e13f3ed179c259990fc38d5dcc0e3c9fac15e998cb99d}
\pessHexLine{efc2ea1137aad4705265deb139d44a8da295077ee5dcc3709fb174a8b2a954b96059a321958c81a1b46c9839a7faa7a9ecec67ccf8876f186e07aaf020737679c4e367bcb0297db3b3b3b376068cda0e39b3c69fe29c59abc5b0c4439d66ca4591d008d93216b8ef8c36467d1403e91228dd15f2918bac9bb2afeb307c8da84ae1bba858e15d6871e1a227e123b0b665f19cc5f015bd3ba22e1d4f0bde7c4fa7}
\pessHexLine{789dbccf73a15d541f9d512071781452b7d7207adc0c1e3541f9255c255bbb616bb7b5db6906b2b5baf7f851a3e1ae481cc115885d9a7df8fdf4e40ca6ae5d7fd2baaf47961410eb4af39c62560c589250c068b8b820a47792fa64ab8df71428c9b1de9dfdfa673fa420c5da62cd227e015812dc408dc8b686f54eb34f3887d1d6305c6e01f6700a493da153b7e92e6effc06c84cf415e666738e397e044f3cd}
\pessHexLine{8c3b998116e3d4e2dec86a643305c32919942346a5714e76d25077d2d5c708c24b70001f863458f169f526a006e4555292a460cddd73dc9d37439f3b7b02f1097341edec1f4b266d992395a2a1b037f4c2055d21ad5634319466940eb1a18616b582669ffe9eb4e7656ff6e91fa7b0f921f53c5f0175c55686a43e048bc394395eebfa0e9d2ea5d7096f1e6f8a930ddcfd2bd3e778c06b80e81dbc6a74edcd22}
\pessHexLine{aab4ae7b78a9497b04054bbdef6a30301e2c7a870da34eb45b8509e28002171a575c2bf76510b6d7243bf03a7e6189154536a5e0308a53a6c72b8e9cb7bfc8b7089e549e8c3a211e246397502de5c8d5dbb5e859d85c2498ecf65cf4f4bbbd1b1165bbbded1752702de7c3fb9741ef0564814b90424d68801f9743098f4582dc58f2df0462600a1ecf9154ee8592cb416417144f57a0b5ab52d65e64b85f2031}
\pessHexLine{abc549f5a14600552f2577990fcf4b787e62a28ccb313a85ab209da66c7d4d68e9a9f3a8caf99855799c81c76a16bfc477b920709f8a7f578c7f618ebf856333d23412168929c9141956266719767952a76be2b43473d58db29a6c7db4e78e00084defdcd1c95a2d1d2e45341fa195afe4d3ed3ce11bf7c543798bebf6dadbc407758a2d35bc1bb6aaf9e9ac52929b5853d27e32a8b2acf292bdc6e4c9603b3a}
\pessHexLine{a9061abdd82cae4a1697d9ca72d50e4eb73c9b6b36e282f7595e6418badc1817f9c97445c47fef63e6f04149758bd90af16d3974f1730bc02a5e5d997b27170d9561f55cb8ca37fbe5b72a8683b4707d555944166bed7edb7953c5176a9618a36861972012b8c87745a3ea643244830592ea162bf20d0303b83c6a6e9f715a9f9140ade004d34a73bdf03516a305d7568c0422e04b887be7bb9c38f0e902f739}
\pessHexLine{fa7ef7a0ee08bd9599f875eda4682e49b38f7f55b9dce9ce3efc113efcda171453c6e8a16661632936fbf8335db5e9bf7ff7559609e3665346571ee65c389af06a1231a8447415f676c285fe418499fd7c0ff512b53eb8fe10b7979aae63efb15d0791b62938884ac3500dd330425145cc3a15e0bf5f5d72f6aed9f083fa914b2107795eb4eacee53c761def620ebbfd9f8ea87ad9e967cdd7ebc3ec1626bec0}
\pessHexLine{5721eedfbdc165e2fe6effb7eb7f504b03041400000008000000210017eb7f967b0800009418000023000000486973746f726963616c2f496e7465676572466169724f726967696e616c2e6c65616ed5584f6fdcc615bfefa7783d85b45774bd417250ac02b16a2305ec44a95204882111a3e5ec72627286cb21b5bb2a0ab44110b8b7a2407b2b7209d016e8bd3de7a3e893f4f76686bb4b892b194e2f75e078}
\pessHexLine{87f3de9bf7f7f7de8c2a2b5337f489b28da9d55414c9af7423e7b2fea5d4563e17aafe75ab476a1fd54b296c5bcb8c09f7537d56abb9d2a23836b6b1a3d1a3839fd1339d1d34e640ea8caada5c880b55a8664d469309c4a474a6a6d2d232979ae4a5acd7a48d3ec8d602df47d34258cb87d03437a0a352aca951a524d3360939f5a9a915086a897f2148e969d166f89a4b9af111235156859a414aa38c4ee80b}
\pessHexLine{6c146649a22e9949286d1db1c6fea524b9823af6c03297aca910cb840e1e8db428a5ad04543879767adad9cc1ee9ec1e990a26848dd3a66ea70d9cd67df8448aac505a3e6db3b96c6e7efd22afa5cd4d916df84b5114084a6f7d5208ed4f71863f55e1c7c7c51cfe6cf2f28558d289ba34cdc75336824e440556c5969c067b7603bf23ff4b53dbe658b86fa35155ab4bd148cae48c5a0dab5f53b4b474482f10}
\pessHexLine{75bafef62f31450b2cfdaf16bf6e884d4ee0188a4e4496c9cc7d4c2af79b2066112785d4f3268fe9f06844b44bd5e585e35fda4048111f9c98d9734dd10c5a2b3afa05b49b2a043a52d76fdeb4c9e3381ed3fd6493388e4723a4d8d49455db888bc29b99ab398ed1b435eb86c14ed597266b0b513fad859ee6f07652b536773651345052490d25f47e3fc45e4dc36a9aa414159ce9ddedb7b79140829a5a964e}
\pessHexLine{cd74c929bbabebab4fe557b236b438bb1d2778101fb6aebcfee30fa463d8421459ce2aec4693f30d417c3ea12734f9e0c3079373fd003b172e639faac682ef7c125801077cfa9bdfafe0d6a51daf9e2c7058aebcb41b3ceed00bc4b55e3f73e5c5fc5665adfc52c22050458bc32308585af8e4d09f3039bcfef66ff1a3f71db36d7d46472e4e6c3a481113ba5883ba40455df16a8fa341622eb8d2e9fafb7f18}
\pessHexLine{2dc7cdd25c7fff4fe6b851882c40e979604e6bc60c1bce2376a57759ea55cc55d220156c3fc2a54f92d423498a047309028fc5ecbc5c006572bb73782f6582a5a999a5485b009b8669d1cdfa4262a59d4f980046118c62f9ad9e3190b0a3b0aa97f46a306b5353311eda8d9834fc57cf8a3330fef86f40a1983650d5af946e90622de92b67fcd6a1f0a75cf4ddd9b7c8b46800ace500f36abc1e6bb918bf96eb}
\pessHexLine{e188bc14f6b54d24ea3593e9d41485b2509b85258ff17742b05c2e9c54af2f84a6631831ee25436dbe96d8f4a5eacb25a90c5799337a45e83b72415e8ddb75578b0ce1eeeaed90d7aab5942337739f863eae2e0b23bf9b5eb0e1208a93c71f9129e55c0c21cfd70656667beb199ded360e7dde0addb4e56fb49a99ba3c35051a67025d35a2eb5373a07527dcf558dca2d3908a0d12f3174a6357bc85010201b6}
\pessHexLine{8a870feb0d56c75dca87faf3bb0310e5ed49cdebb73629ca178c420bc69df3fea9fe508f61bd9d80633d0cebb3be038e31bf47b23b3128448cad832931b8ffeec82185da31fdf8afa18e8620b55c70c10cf6e0adbaacd1bf5bc8fbeecfb70e49960e29612f120944473fdfa0df1455ecc60d53fb4abd58a753b4724b12a6bd0dec86583a2be1c6c9839eaf9c6d1b3818ccac69a1aa0a41ef5ce4b32cdd66554f}
\pessHexLine{2071bca3cfea44e99a641c7b1075c738af6fe69963548ab1cacd6d1d2e7296a7338571859264a39b07d59fd87d3a37748ef57f1841afbffb13556699966d31fe543409fe051695e5d947c12b8564c0d6a649e780a3c01b1cb6edd9dbbad9e9259c81b98abb4e72bff15622e259b01eb68baa2ad6774202e252f1d4de79cb73ec818854e94b51a8ac4f3cdc433ad2015873c6f140fa5bed31e0771409fc7aae78}
\pessHexLine{24e2140fb55fe163631a743af1f0f113142b7f649ef727089c5bf148e32660120100b9e3571ca852bc9624085222b83883fa001eac35fa561c0853b007f8a912207cb2604ef409bff25ebe948996ef31f87ba695ebd0c1ec6ec6f7cd68696ac07a276a3b694655a852dc42001c3fc49d02ae45446e1a0f02d190e44cadba16d157242c674860b48e20c36120123380f3aa9bd7b03d98326e32dda2c8465b3036}
\pessHexLine{ec3370c76e95d5a672ab98d8921696b8d07b0edc9c1a3fcc0fba022e97ab5367e23e38c3641eeae1dd454c06fa8c4b3054615d7363ff9f67d95d0d6093db2ef17cae7117701de08a3bc0f166501198091ca00f31f551fd6a17d5ffbf32bc60515d6a45b792b423ab0399cbb9613287e4050f080c94475e4977af63d929d048ea2c750292a437d8e7c5182533c6f027b3304b0e1a87ed768a66e54bf04eebf617}
\pessHexLine{66ef64c465eca6dc70ec7604da161eb7c408765dfff53f0401f166911701fa2bf64237f1f8bda1a795c44e4d257ba9d791f315636820e016d6a5df782f5a74dd7bd3d460d66e87b98bd1b597cd15c2f9c219d25d1ae6c6f80fbe51cf11de3b87a4d54ef6ed1b93e0e860f746faf0a564300bac9a738cec662cbb3f0d38eeb02e9fbbb3bc53fc8eeb82ce742d7736a3af7074a205bfac34a95ca4dd4f359bbdc7}
\pessHexLine{0d3c292b476e5559095ce2c0f30ab25ae9a68c2993dab61c230dfc22f09f516b714be57bcf40e785a973797fe7757d3424d80b66399de6a88c42ba578b7daf19835718de780700761aa819ede030a3bbf69933a35d44761b3480a1240b2bb7360b30bb2f15661afed0cdab504835eeee6cda06ca03e447a3ae97fc842e7267a3701e83aaf777870de51d2d21dcec418a85ad0ac5039d96ab863d11ba76f7b9db}
\pessHexLine{b09cd1be9cfb0d73ebc11bd4a159f741646870bc9534bda704dfb18a66672ef6fd6a77369eb9f7b1255fa4bff903ffef1b56f72d9f45c076cfbbc8aee0786b8507a52bd2e6863ac7dd737372b13e36a0e24768870e4ed12b566e87697bcd1e70857bf448ef7810e1d0ebabf876081d44cac5f65575f77136e912858ede26c57b7719469900327b248f330860a0aa5d0ee6fa6cb47305928bb39d77962111bbc9}
\pessHexLine{351af1bbffded7f2ff02504b030414000000080000002100f102dafba0060000a314000022000000486973746f726963616c2f496e74656765724661697250726f6772616d2e6c65616ebd58cd6e1b3710beeb29a6a77213796da737b74aa1380912a08d833805ac1a8640ed5212abfdcb926b4bf9393528d06b81a2a722971edae7e89bf8493a43727729796dab69d00049b8cbd9f9f9e69be150322df252c3}
\pessHexLine{13a9745eca8827e1d34c8b99285ff06c719867bacc939ebc22f440967a1ef3d5f352a642d502df723d4fe4247cc8350f1fcb4c091d1ee346afb7bbf3190c612a33a905e4952e2abd5394795c45329b01ae66254f219fc224afb258c430e5b2dc99480d25fa0171c92f54084799e86934880a20962ae265ac40cfa582b2ca4234702e22f490f424229be9392c20ca3355a18fb82455a86567b797717c53f048c0}
\pessHexLine{f347c7c775c88fd1e673eb4a2f2f44060f0586f040bac5309961f47a9e7ec32f36debc103fa065996f4abee4059a208c9e7035870e688d1d15e17f313c90b3a342941c4350bd9ecc101d2dcf498185870de1005eae0a11e0ff97ef7f85cb9f7e31cf703117a5e801bc855268604bdc1f9250fde510f6ec2e81c952fb7900acc815aef7be4a037813dbb7ef806562a9f1011308a9b1d1aa89d7b5b2f8ee7ed0eb}
\pessHexLine{657916e529e6944f1201ca4261433b4cb85244995eef9c97d208bca9e37807a768445304c3b35e2f165390b1e009017ce079b4e183792699a1096adc8790c25ec2e03e145529686bd96e51cc2950a826b0c17ddc0224887e8afa9f89ef4599e3fec1002e3ffc895261263ebffcf097119a6012481bab3239cd4b937966700910bd69958124a38dd3163a1904361822b1798df127aa467d9bc8d85161e8340cae}
\pessHexLine{0f91a93c15b00c36231dafc5d98440bbb4401e95355d0f7901c6b73a9c9c0ca45c47735c5e20858d0e32803916be75f3fc168c0f06843a581beb0612f9c4584432b32991d3047a8cede1691401db3bb87cff7b00fbb7637338cf25566d7c1595107b5341da3701612972b40505c2689ee74a100e4d025bf7a6bee77a2ef252a436bfe356c8ab9562ad1ee2e0b6f80c9e461f30df6a11c0005843a42208c5b2c0}
\pessHexLine{5deba489d0c4169ef32420b24e56a8caf508244a5167cbb600f381c2b60ca78d95bed1deaf6df42993636be5aced0e5ea5c8794da2882beca069cb88b7f09aca86a04bc58cbb77aac268d3fa23b00ee459b2bac10be2a7e705fd114b8e8163e39e95c37276b5f84c46833584acbb8e6cd84ecbdb8956579891c0d73d9fe5b65d1a7273873d37d8b7a420be7b9c58aff1ffca90fa1874c5749529ebd5d6d0c521}
\pessHexLine{c82c04d38f658a33df77567caaf48deaff93309bce74308617057ed332a6ee75b6f63bfbdd3a608e42b97bb4ee5fd301d52a4dbf74263d601ab9b6255a22232ab2a54d922bf589c9b275dbd8d99a37eef9f2e73ff08c37e676d917f7ee58bfa9fa1a6251cab8cbd9469fecaf97c819548aa63d86352a2329b268d5cd6faff3bad21f8b57953c87372730ba3a3a9c9cb5eb11ae9f619ed242afcc46f330b25c61}
\pessHexLine{02159c60603fc2c8a13baa3b007505bfd99c74a039250dcb2018f882a34670ba868b830545dc7ebffda8ef5c0e698a1d1bea82292b4b1a11e2d43aa6a9ca1a5f9954eeef32ff331899d40477a6b0ea008d06ec4f8219a174f2f76fd702c56833f04018d47cea44b3a566378675b888f5b2bf0a3e12528abe794360d28b313df59f718d324a8fd32ae9bb7b0a2ec7284511dbd276ef6d1a283be534318d14e776}
\pessHexLine{747fbc9de0ca0896c87b7b36157419f02b5ed9491b35accde42aacb3103403b9da621847b0d09e9d7c942509730e5a5470c04d8b927ab63fc11a0b8ca9302f63513e55f9d1944e5a8c24581f858cffaee3dd14464b22757653005e7fb3c4dae868cc02a69a2832a717b1166385974b0c07b19ea2d799d23c8bf07644e66ea3a3eaa0e3c61cbf0c3aea1aef0dedb5c1216cef0e9d38ff0bb783f6e6117b543700}
\pessHexLine{34f312f1b3bc80d38d43d0368df56ed999cd50e78fecee5661bb89caddab6fbb39625758d412945166c6b58559db5bd35502acbf400e2fecfcbed76f26764bce86aba82914894cf7909946747177bf15f6ef7b4d88ce7ffb7661de6b2e935639e9a45f0a509c363cc2db4f6bc6b7089cd637c733bf0ceaf02d8b1dedb740e1d632682260d66e4891a0a6c55664bfe2c14792bf9d2217ed14e9063b6376cef10c}
\pessHexLine{47c3afe8dce93c75bec3cdca2cd9cc1ec5eb315f7f6ccc06334032f22ad1d62137b6769e05f6e4a24a216fecd3e6bd82627fdd15fb6bbf02801d57131a5cb0f273cb3cbc4d8e2df5cc00bbf0065faf706dca6eb8e978b272ee1cc6d108a74cb67684b3938381230e1bd9a59fcb3adf2695ba2b1e8fde3adca77fee057e884148336da8b174147c3df6c0dae828b51eaf858cdd2f456c41a78f2dcff6e7916d1a}
\pessHexLine{8cc862fa7bed4f71ff00504b03041400000008000000210088e796d89c0800005219000023000000486973746f726963616c2f496e74656765724661697253657175656e63652e6c65616ead594b6fe4c611bef357544e2177a9d1636f2b4f00c98e60030bdbb16c04c842207a86cd614b6437976cce431b03c6c208e2630238b7c039e490fc83fc9ef925a9ae6e923d9cd1c34e0e82a87e54577df5d5a35ba2}
\pessHexLine{ac54ade153d168558b392b269f49cd17bcbe62a2feb2568b9a9581b08bbefcedf5f5e4772d93ba2dbf9122537579ad8a25af83e0f8e8577025d63c3d4a79a573982bdcd2082d94042653c884149a43cd752d7803b815aa7cd39803a166f20e2a7b543309be916dc353680aa51b28d90637b114d2b62c37b4b40195c19cd5a990ac107a034af2095c80162557ad0656acd8a609f0a8b696781413455b73d24234}
\pessHexLine{20e4bc6853942f24e89c9b73676c2648106f5006d328ede83890ace44dc5e6dc9a7d00155571099f70d9f04be13e2e8a05a2a8f3f20d5b8d46be66158aea4ec393e61f2ba96b557872fac55ff15b3e27f00ec18d62d0d64f59930752490375abd9ace0d0d84d56e2c7056b08e02058b25ad082f7177009afe1eb4dc5bf0d829467301388cb7b8e83dbef7ffc16c20cbf2e60fba7bf82331337f00807dfa7dd1a}
\pessHexLine{7ff202d2d1e290bf4ca300e08f90c430412fc01aa6bf810cd6c3a07178093948bed6667218c95a09c20c915e1984b444444180ce52352f6922293993f0f64a488d96c0c5cdf07d7963ace9750d2bfcf2948d1eb4305ce0f8258d6fbfff3b5a8cea028422e5ac30de0c9d4655144df8ba42a461311da6ab7ed498c08c09dede0c98b70d5e4f61b641f928b1b56eae60857e27840c64b4bfc1b083b7e6d8b89314}
\pessHexLine{5748e5c4cab9b1ab77b014396e24c569b392c5662c81f01b24001478de6bf89cff81d70a25a16edb9ffe954f24fff5f6a77fd30abe66a8f65cc9457d512f206c2d19c932c41dcac1b610adb78a44965f25ab2a8c360ff5cb9fc3a6d4916620127da1b875d44f590830dfec11ca8cf59472aa1c22959d7a8256cf23d5e533a8d46be29309a670884e61cfa785e3d1cfa18f65803def6916f5101ee4d158caf398}
\pessHexLine{8432ff5f5cb2352064066b43a2d079241a93886c3ae9d9c2e8eff4e5e9408d538ce70da47c8ed6444491c44cda13184ae8a94143fbcce8b41874f03860bdee7bbc173c98974dd19b077c990ebebc3740f69980643ce2c4a69dcf7137f9cef7db689fe7b658e4310e398d12f44a83b208eb0a6beea38cbfebedcef12bddfef0cfbb6867112e98a25ee1e74c4f9a7696b0344de64cce7901397aec6fffb1397ee0}
\pessHexLine{778751787784304135f80095d9f7006a77f7887e9e567b9e19c7a331b64269b9ef9d83b9bdf7979a698674458237719d15486f33656ce56bacee4dc2df91c52a4bb0ee1a777a1ec1f38ccb72b6e4a0918f0db557e12de6291f5431bdc5afe58e69a2537fc7809cf05c1e567f39561f99326b34dc9e036a8ec2ea15bcedd588fb027bb3abf410088e2235af38d39f50bf378401fd7258ff3804e2097d6a1b83fe}
\pessHexLine{ce1407bd70b35348c5566a23550f7247bba6e90b7d207c347c74de458cb72336ae29db22315112c38bde065d6f1e227af845452231cc538a677d28df78abc2918ad1281161b7c67d1c860050b640e9798e9f26fe4d3cab92fb9111da8103c7e06223da426b0caacc60e5a38aa389cdbda3187adaf0c16ccbbc8176c36153faa4412f6c607010d60e2451c156263030282c23c973d8044336f2e138058e6b111d}
\pessHexLine{f7602e84deff56a9983e7ecfc522d75ec28b1d12989eca4491c95e267da00ada937d66f50113773053363542ac32d6f6a1e6ed27165ae6ca9da23fe6acc17b92ea8000cfc5d68da21b1e686227bc82359980a5795630adb9fc05bec7fb43d10c31481e1e565086c7bec036b97837321f760b7adfae9bdc2a21072aae045ecafe473dc25aa9d2e5779a886c465fe17a0cd3b3d726cd1fbf029c265ff2a6d9413d}
\pessHexLine{7a78d5c0e30eb3ca1a14c1d9d079994e07fb4885723c30e09aebc967489df084646397617b2091819a88e6da780a719038c18b86c3496c927185974f4a5a121ba144b6a5ed95a83abc31120a859a39542952684aa43b2dc6a863a45e99dae4c99215d1f4100c4676e8261c6b218926cda62cbb4366c6c43dcff6273573f42964114c5d4dea8fd943af83ce969bdd5363b73adebb444f905c3b813d8ea507547b}
\pessHexLine{38a00cd043d913693c5337c034bce94c3668bfe1d45e5a8684afce5e84968034f0f214096448737afceaccb3cbaa16a66289253f1159b6fdf01db599f6256429f4060b7459d5b49aceea0fe988ec0a344572522ad33161a53674b71db690acb61981f6e7ac30bd4d786a353ddbe5f2611fec0929d4cacc98b56565f25699504ed9db8f1be639930bde1f814d33fe207a28a313f78e6835de3b5951f64d308949}
\pessHexLine{bee82a616fc415130531edf0369bfb2ce667fb66788c8ac766b8a4ec9e81fab6abda7ef86004556a65bc657f65dab8ecdda0d159e0611e1c1f1dc1153d641dd125a2ee5f69b0afc5cb0466050eaad5733cb68961d66a332195b6450eab1b26eac0b1811f39d3303c5b1c9f351c3b9eacc6c466dea5284c779ec6e855aacba24d5b51cfb87325d9c9918f36eff6f26293667e3fce234e31363d890e46bf9beffa}
\pessHexLine{91e9c9d337d2755749097c6998bfdefef00f77ff714d003f779d293b77057ca7c0e36f8ad4fcde2bf14eb96e412cf95337dae7dc522d2fb5d28c58b9fdf35f40c4872fab0e0cf1c26bc7ddfbc280a4c3c8694ed239c35e2f340dbf95b47b5fdc93808176e2e59a0e481b4d787318c44cc1b4b9ddcc233a776bcc25637cf4edde2a16f90723434d94a3c0866bea9fb0ad33bd9ac97ba6bfebce37b5e8d65eaefb}
\pessHexLine{e34c12ecd015bd909297092abb340f33fe4986bd27f0d1e3e877171be2c4b0b0eff0cc7b7192097973ee6563778c6d9b42839a3382f4e311f6ec8d7970a5cc808a18868cdbc18e7fa6093404f52ac13e38b67d26ae2b489eeaf3ac311df3fd6e4f0cd3c86b8490c824a29ba1cd728934f9c58962d47f3d2b630c19217a2c991f481c163153ec1deb884bc823a77f30e0c6df057bb00da0cdcda33a4b857d08ef}
\pessHexLine{11bbefa2df15b0fba96b9b319f904070a9e7de7ba5eab0eb5aafc40470c0656a7e1efcb7c07f01504b03041400000008000000210027b3f381b0020000d004000020000000486973746f726963616c2f496e746567657246696e69746552756e2e6c65616e85544d6fd43010bde7573c6e894853752b71a8baa045a52a5281aa3d566de4cdce6e2c623bb59d6dbb881308b537848438960312f03bf827fb4b18}
\pessHexLine{27bba55f1297c47e1acfbc99f76ca96a633d76a4f3c6ca4254d94bed69427687c4a8929a5e09f7d645b20bdb7b7170906d917634a8261cef4bb52b4ea36875e511b6c893555273265960281ca1081f33862f09b24b0bb13c9832045e4ea416150a63ec88579e5c8695d5480b45ae1605753517a4b639bda7fd4647a6268d057ae06d53f8c6121ee28e7b7c3be4b95c640905f6ac31e36515ecc9a9f183a220e7}
\pessHexLine{b04f4e8e1ada164a56e7512486434b53ec0969116b6c60fef16b828d3e989a238f98ffd009fe7cbb8344231ac334be6e3cde2d0ebe472c78d50660fee9cb2219ded45e1a8db8ada243fa08889da9a6847897079c99f1b68648924c891ae3466386fe53c4b571321c759c6f96ada5b80df49228622d8c25b5a09217c65a2afe47292e6b06bdf1ac94c063ac6113bde3c08c8901f38b0f98a5cbee04fa70461173}
\pessHexLine{9a5ffc0c3c30bffc1ecab7fba9a81ae2a080f76fec7a618ac3734e68865e70fdf9d5af3a1d9b468fd2b24a4b9b6a4ae9647ef53b04b6c360f6aaaed877b7a7d2728a87e7706c5b81431657494769d7408a36d6352a0ff147689cd4139475386769ccbe09a56fcdb2be3bcb9a67992e2ae0b06bbce37a942a761d33ab2ae9828a02b122954bcd212e53b5455925f7319b800b3fcbb93fe641678245298c9ed881}
\pessHexLine{9d045f7373af85079d84dbb682818732ceb30aeb6b61f0ec5ad5ba5de851074aadaf419e66b88374568a86af27dbe8fa7eb6b76d698a80e68e842dcadcc919ddb4852bc30bb0c1cd6f62bd176c1a77c9759255a427bec43158e2cb1f5cffc93f35ed290edbc0bc8b4ad9569f7998a7b96aaaa3eb5eb9b92c8015e5e1c7ef42e95b114754c81125ed9a5d35617d23e2261f7e17fe02504b030414000000080000}
\pessHexLine{00210038857e15850500004f0d000021000000486973746f726963616c2f496e746567657246696e697465576f726b2e6c65616e8557cd8ee34410befb298a13f6c49b25c9204476675783c46af81f312b711865ad9ea41db7d66e876e3b7166e1c082d0ee1509b87240e211e00c6f9227a1aada769c9fd93d4c6cf74fd5575f7d55dda3b2456e0ab850b6c88d9a8ab4ff892ee45c9a274aab427e5d6a4fddb5}
\pessHexLine{e42ac1f14f73f586251752cc52a5e5a55199306bcfbb7fef1d78aa32094522c1c8581aa9a712667979934ab053a121d73c7993977a26677023ac8429fef4e1aabcb1b2804cd8e7d6130687736d0b534e0b5c97931da16720c534c1996c218cb268cc20060b02f7e5b6806295432af5bc48ee6958e56666fb70efbea74526ed42a089cb8fafae7649f82637cfbd7c2135cf5d9a3c8f9b05d0a582d6c1f1c0619f}
\pessHexLine{d5fd755f704cde4cc6c845269486316c7efa15363fff029f23ade0f3ef47799e06f0dfef34e7017c07efc1d923f0afaf27937010f088ea0d700c5f01e32c307adc363e6bacaa7662656998a6fb837e2616e0c72245aac763f8f7ef007abd9d3964b999620bfeca863c3fec9d9eac6cdf511a781ea62e3732abfd454b91e246bf0e27c0875f23d1417f70c6a9044d486ed6a0f40c73a930671a1e3e7804167515}
\pessHexLine{8934856bb727e4e5937d1f2be2fd0e1743d8bcfe13fcd313dd1b0427c367b52b8ca1eb6ca58a84c9bb95262746c973e375c233b69c4e71a54a1a7213b144c1aa5b49161958e44800cdf36c22d7e9ba454f19ac898ac402f534db19429ec32e6b61d768b8c857116198b0718d9a4179a333e74125e197a2e8137cdc806450a8c1c4096a9ac8e973ca1852c32a629afc0ad6cd8093d518be5a3021875ac3183d27}
\pessHexLine{9b92c2b565f6995c9384aa7a78b93b4c04fb2a866af3fa8f356c5efd0525667bd91f50696bb03976803548d29bceb50c4bd4d112ff8627554d47ef14c5b4306a290a6e169c70a535d6dc8b7384fa74bd90dfa366f1f59cabc4c1f5d336ca738cc86935b5fd18d37d855e1f438cc557518e111e02ec00aab68082b37a0fae3fa21874d24a46ab94ac9938e54f6a49680957b054b87359481014396b540dd79cf9}
\pessHexLine{1655d87e3e0e93502575e66e4481bdec2073db183b99e28ceee6b3c9d92d85102b431b9c1828730182a434ddb6f58fccacb99f54e13a08c25b4a48e090189c7b519718d22ef0ed095518535f975da39e4ba10cd6de81745cc7e148f3f88906518f57b6d3a0f411cc8e06c26cfb83807f0f80a786912f72ab08053595d4f407e1dec010e3625100458796a87ff9d41c9eb9601ba961c075f37a5bd83e7123a89b}
\pessHexLine{e565b1280b10ad623a3d0017856e3eb479ba94bba5ce81d6ef1ced4e6720b6a8ee515b7303143bb60f34cadfe766ee18889980baa3065dc553cbc615b22ab85eb9732504d2d5936ff1f0bb14a6e08f4e7e0212496bb18e47d401b1904257f235f28e9d7026a76a2623f96d4447073e27505aa5e74cfe16b8d30ca7714f7e90ec2683bbfc9b73e1db8c4e8b31e887a3613735ee14183efbe0fd36356f1764f7a0}
\pessHexLine{6a58c384a0d9aa39efceda03a5aeeacadeddc2278d9129063b06daea508d066483fa3735f95446f4306a9e90f4d7e0980cf81df33917416b882e34fb55ef2734506d5ebdaa2c73d0a91ecc67cdc56084b227d7416fd472d248a37a972c343172847e26b3c845a3e218498f823e06ecef1cf318d06fffe0f6606b8b2f63fec141d36943b0464c086930ea0269a06c5efeb03d599c06ea53a7bbe6e591358d9d69}
\pessHexLine{22f41c8fc4ce99850e7b9d6f02b073f2d40c8d6a0b9d2ac65bcf4161d2d5f2e4814bcd36f08bb67f452e4dddc68b99a0709de223d23cf3e42037808f346ccc2841657c112f362bb846300ce282471a1cc75174c4c0302216917768c8513bdb766647ac6ea6449d19926d56a6245b7c20cd49be6aee5b8ec7e187d02a97b4dfb1f0f2d0023e62c449fa2479f646646777d78f47cac5ed62e7e819fd8e861daf43}
\pessHexLine{ef80d63d2258129d6b63f75468e976d47a7871bbebbf84ff01504b030414000000080000002100f39309a7751100002a35000026000000486973746f726963616c2f496e7465676572486561646c696e65426174636865732e6c65616eed5b4b8f1cc971bed7af489f5835db2c725a10200f9712f85aecda2b8b5812cb03312c6477654f95a65e5355cde99ef502f27a21acaec60a3a09126001b201df7d97ef}
\pessHexLine{fb23e697f88b88ccacaa9e1e0ec995641fa415d9f5c88c8c8ce71791c5bc6ceab6571fe75d5fb7f95217f1635375e633d3983eeff3ba0a7219f153dd6745be881feb5ec7ffa4fbf8d3fac4bd7bfae4d9b3f819ae1ed55d7fe5a1491fe74b22a5db6d10dcb9fd77ea676d9ad39d6ada7a69ba2eaf4e54bd527d66547f5eab9438b8bd6875b5cc54af1bd329ddf3dbbfbff383b93255dad479d5c7c12718d913d3}
\pessHexLine{aad3655398549dd76ddaa9a5ae548b1de8fe9e32af4da5f4aa37adeac00c969a296ddfda092aef82aaeef1f83cef2bf013ab17462deb7525ab6281a2537d2d3775d9e836efeaeacea9d9aab65e83267158a56a99e9f6c4041896b72a278e4a30a869efaa339886258b6dac9e834eb75ed2d61566ac69945a77a0422b602f2c87206df5b9dbbfbc325daf1745de65e09c186941c1a4b7532f5fb5c8db3e4b352e}
\pessHexLine{c07e1aabdb7782a002c1aed14b233af9a4eacd89693f363a2dc0fa43dd2f33d30541dd40524fb15cfbd0120982d7d82a5634ea8b17ea813a52cfb78df952bd7c6c96794acf9f9ca917c7a4d4dbea19495da73fc73ad88d2822af140909d7a69da9ee346f1ad275ebadab23bd6b4516804568521c3ccfacf0a1b2d62c99505d19a274c79cad7591f7db911a54d79b46816bacd63566495a6d74def2de53b31a78}
\pessHexLine{0a899723f5425dfef2dfd4e5d77f8870f3290cdf3ef959c38a0a5fa8fff98d7a11d1df975fff3a50ea9fd5cb63fa2b3956f77facc20accccd4dd88df6cd4d191daf25f1ddee29952f98a77bd51f7f977ab2ebff923ee2e7ff57b5c438d58a3aba1e37033db46337518f12c5374862f942a4caf5a75747f609de8847699c88e0adbf870a6da78ae3e201a6476756b4a3f2981384ff76c3adc747ee31001530b27}
\pessHexLine{2b6dba08542f7ff5075cc585a94efa8cb8596c3136afd2355b1bde91bf642c862a2f48361d8c5ebd74b48ef9d592b4bca1d179e624b4d464ec03813792f044b623192b195857c57677345e35b011f5e1bd1f8f07d186ed661222774c41e580474119277a8f003bf2a11b25f8c505bf25a3f952840969ed91e821ec81f57ee1a47e816797df7c43822013b920a18f6f0fd966e4f11f99ce055391abf97be98476}
\pessHexLine{9dfd1914e3e8bc837686294e45a3077ffa6f55990deecd40c4f193f97bb3d1cb5e5dfeee3f165b5e62e67e3313cfe9afc3cbdffde740b15ef41a3108e3333dcb16b32c9d65a7184192c3a6f7d0652b294dc92692d4ab04d72a51987edd9b81ea1e0ba25871930189cd749c29f1142ef714e1eb3cef3073b5464c550b923f11d1ec9474b588ec3c5336fdf65a7ba3f59db55d7ef30b22c00636e3bb85bf13e262}
\pessHexLine{590be693ee166f6f61ef6b51d75b50a65f1b89ed47ea4fff155e1b5123cfa4fc0fc8a0ad6146f7762c16d6c116c8021baf011329ac418812627e125ad3d22312c4ce3132352531a6138d0965c8a89846aa868a33ba1009bbc00d6d9de1e1782b0b4a429b89acc714375b3fde697e4b03d9185b53901d36d65ad830ed163cf7d10ec1edc212dc0ea6b4b3b252ad286d62f13164892d911655bb2aa0b36c3403be}
\pessHexLine{8687d307e25337712ac2cea66c9ab35b3b72da0a9336544f06b38c689c1bb3d8d2027dab5556ddb36cb021c1bf417986c7439470bebfd9c69801b64266683b481002c2c6a1ba5b71b72d4b3bcc9c454eb66271584dcb507316dc20472d72ccf486e4a86f0d11ab5b2f1014861ddea48a6cc12416b7822b92c72b6678cf1b325462f5d6c02b69f07dd612861723d5cb1a212f4242a1459891e81a7658e032d233}
\pessHexLine{c590f211e36946be0b5da01c806197068f6e93ed30e466c04cc8133832ef0194973d10a2022a6fd6bd8780349cf1e98d68e81a1408cb0a0497f1cab03357eec4f4e005c4433712b037b01e84b79440b28dfe23f78d224443478c78dac57944303e0c2827e035613c7e42308f1fcc4758cf6dec9db09e97c614eb853f041c0a3de28b8bfa64fec16184ff1f5c8581c4fd12b681fbb7d872e0c24f774574cc79c2}
\pessHexLine{d50a1364d9c8603d168dec9071f07ed1cbe48825d79eab97d355847d8120e45deb6a5517a9971f9ea078ab606c3750272d24bcb3c4ae43b5b04ed3a45c1733ba46c6a56bc2a262de6e406112fc900c32bd47835d5dacc5f4de0f6f5ed1ea5f0e6fa62374e796f5e8eeaaecc519fd00562e2ad78976056ad342c93008455de90c66dc4588257524fc5eb61b8c301c3de60096af5614bfb016bc68dfd3399ecbef}
\pessHexLine{7c82dfbc52348af40661e57d3deb30cebb67a483cb5f7eabc249711daf00aa5e48c381009f9f636738615314ee5ba0afba0d38685a80c32b0e00f762965d58642b21ccd2a1ed2666033e2596ef4cbb8a8baf1aa430a6b28b6008ef3bcc27548f2326183f5853dac860eea77f15ae77f919ec69e0dc1613dd35de3202a8e2363b1895b1bc87a7d7fb40e7b2ff1b1da11b23c77733f4410b1fe9a233b129f21241}
\pessHexLine{201d6a00a93bc49bc2eb88e275e7b63ff0a368ca8eafb4e032daff1cf8353b05120aea12f5dc4e63084af72ed51a529ee130488dad4e7d710a4520b77ea942e48d1a79e3483d18776208459f93b23ea23e12bf79c00979f2c03b9f10499f73c3cc523c8f5ce2a2903d3f38f56ea59b06aa0bc75d81555ef4a6fda96ec023769b4402f5025bcdbeeccf6b89ec0c4e1ea8a23e37ad34da60080e8a606e2e37a9a9}
\pessHexLine{20954ac3731503d2ba90365eb52e179859af02eaf049ef927a5ceac0bc36edf64065dc8eddce406959ac532a37d695ed18aed685f20dbf1cc18b408e0f5c422b215b4e8499b0528f55abd37c0ddbbffcea17eabb6f2d9b2c7d5b46b257dc551fca2b2a5f2ebffa173ce2db0319cf227c45340ebefb56867ce586f04b7a2aca7854574b68dc703339763bdcc309a659c39bdf3d08a7d3902da9c1f969dd8da71e}
\pessHexLine{cc5f55d141383f082b4093e80e2fffc1a157ac6087c584b1106a50e198f7efbe7d358f0048cf04cd518e8661d22dd9b5c8040f681e4b62540d7667ae04a45930083269fc289607fdc5958145187b2531c106a4572241bf2aa42769fe9add847f563d47d20e3ec67647ed5198291956a11a0dd9d4301ae0676e9babbecdf19c9bc9848a5da79d612b18229b4d495018bf6e8a7ca97ba069bd12142dad69d77ccd}
\pessHexLine{4c0b5bee30ad1dad886836b4edef05dcb4e716b14f54b0cc99b2ca53e2eb04d5eb562f31ccbcd6c55af75c42eb65663db50d744b1e53e4f00c6e932b6ec9639513440d6c6f5d21c02c098b59f7eaeb1efce8e2a46e61eda507fb48057997a9f0214c609a7159074f51487068b1e127da97dc09513d8ce55464ab4e9d59bfa93828a98f8e4946b7603e43ea3f1c3a25434291d6efc5ccf68f6d5251937c340d65}
\pessHexLine{e1c3d84633214a7fcf11762785806cda96017f819d8756aa0f9580f06ca81a0ed866a95a808b1d9c46b666e06bef95d61b844a60fb7fc1a808241a17a6ad39f6ca0baa31360c13df521ec1d0e74048975edad5f07f351325bca2cf09d3a2ca0104970b943a81a59f488c90902028c049213167097e13a40b17289c8492b2aeeaa4cd4f32948a8ba3fbc43618bcaa47f8489e52cb842f3ea9be8f4e6d76ac4b02}
\pessHexLine{4f470ab9b33343df514449d19f3a82e78a8ec13633e5652c4f6c25b161a21bae1a846034542013ab094fea3ae5876e079601673ebe29f9af70867de635942f4375e2979dd42fc3239b4adebe929920d1bc9f5d10db1652d265e051a3e1cd5cefdc8d8386b68185e1cdfd0bdb91b299c36b2c6ed715f723c53c327685510573e1fadaeaa508068367e6ecd8f317ec02d2efe12be497476a7f3532e860b2914d37}
\pessHexLine{bb692f83649b59d6bc05c60fc32b5597733d429aa19708f83db6bd37e67f610af823f6ba719dd70d3704a5b48dfcb5f38051b3736052cf12d413964ddf01f388908b90cd047b3bc741f0209741adb35ba46c66d9f62d4bab66aa7f7faea1c706b0e9bc9031c0ee1ae5f2667cb31d1d47f089ee04800c77c391f167a6cbd3b5f94897396cfb69febaee1fc8d9341d173f6deb7a158f86339d87d8e2d3362fcdc7}
\pessHexLine{1ae19c71c93fd0993c5532b705829cac3522666f8ce007c615b2f6e8e8da9ef573db8ba1517b1470af917a79e3d3eebc02c8c1c8a62eb684aae9ccdf9ea0038d2cf422a763613adae778e34ef203c0172cb96e2b463dc2067715d311e0e1361c8a28008c0cd6c5509c91b803e2138cedb69130ef896bb89f1b0aebbe2920b19861ae85bc40bb2e44672df79a8e18062335d9b93659b9c82cc15a8820a3da804e}
\pessHexLine{f3658f12b2f319a4031a8e81b8d7a7806d1477a32941e223df9925bc81640f699b81a6ebb73e37d4d5dc439af8cba3fb7cc06473006ff0ee878caf01c4f225e4796441be0af30ab56fa72ca9285eea3655b7e1f6bb2ff252531fae2143fc4718867b21535ce2a080f7d0b51f734656ba2d3d192930526b0d76737914af0add53d4f2341812b80265aa077fdbadcbb8cb2fcc4ef1e26914a8e240a5cc3710181b}
\pessHexLine{7f3870f590961d674600597844f929268563fdfaf384ddc9ec4f34fcd44afaf04e787817e5d2e1076106ffe302e906d68f2ebffe2d56b813f26a7cc726e5cb2fec212ea99ae0d5e9f86e37378319a48f0812bbaa1b46a33b29db37145cea9e2a7a92c2f7be9a24714f6d776d9bd9f73c4681379a49764d30e5bb7f8779ef68e55d36391f094dbd2dfc1dba45d421856f207323ce87bbb1646a876a277cd8b0e1}
\pessHexLine{ac5afcd9da36799f75ba31560d395c3f7045d2335a00198455cd6894f357a27e92443376a584343fae26e258f0462b1d3c709dcf324a688894be8f721d6c4dfc7f991d2f542cceb468817ce811b7836ff4e00966a3f344800b20a329be28754320bcb3208393372fc478413c84b1d2238b8e6cbb50b8e2642cc75a1bbf416e7ab191dafec0a8fdc74752b3712709734c95ceec4af1a1bf9a1f07d3a2e1ea2c97}
\pessHexLine{e3b9c878d09ea8d110dbafa2306c47a382a91b09c9de4e6da3e091b49c38e7d963b15c3efdb2f1ce7ee2160e4d26cabaaba246bee6cfd94c4eb61205c2d0f4f33c4ad9b062f91e2b87cdaedabae4316e91d6d86f0662f50957ec81fb720faf4e801d50bb178a3a605285ad72f9dcaea7578b757a62fa2360dc717e27a1a4fce19849032469db752624c5df91712362c60d116ce35c7a73b86f01ade83c78c135}
\pessHexLine{3a3041654c4a4e635a33c9ede286c44f221c50fb6c4162d9e95b7dee737953bbd619129fab95db8e525f48adaa5752277f8edf03d783c21506bb2f3f0ced0ac3315a86caeb1b5a69fbb81a22d38fee82c89bda69e3e9e08b7a69f8fd9cbe259b1cf29592d9aa29ebb681e68e31790c37d3c6277dd24f74ed357a9b405882e68b9e7b6b84eaf10c2a7d0df546bbf7c3c161c9b5eb8e400fca119a97716eb5a63e}
\pessHexLine{a7fa5e7e566051842c650f75e6a96f87b7a38f92e8b301a9f54a5686dfaded6dbe92c974e63d72e07206d6b8e4e74e5de9dc976de08d136c1b005c226056759f9cd03e238ff10751ae5b30540a8c9a1f7424817dfb9644d47323915b99b754491070545b64ee23877d3222e14ba27a69bf8ebb27df5b446aee3521edeea92ac2cf0f98af296363298f59c0f6c75c0c0d54e122e10dfbf5e443d29173c8527ebf}
\pessHexLine{a34d503d291ba9b8b5c2fbe113e9886a4861dd47f4ddd6eb70047c53277ae43a579ad1fe687858c47673eb95dd26f7148a6520672ddc987a8705bdac47cbdae27cd4974216c71f798cc47d32ea1d2336e6abdcd63f140b75d1d5c8772bc20ef40d822bd7f83be451bdb55cf7f56a65cf74862fa8476de7583d1bce28a474a2cc00d8de4ae9552f3ad3beb61fe8528e61526252b42cedd35789bee53cfad697fa}
\pessHexLine{dd9380edd8f85b31f6b762ecffa418a325eb53b7775f60ec2e35d4539eeef7aaaafe9c35d53b54547ecbfcd1a02d42dfb60645c4b2d2f5649e10996989f299f9b911d8b824889bca3dab157246cc5b58139f73157be7076cd1531ad04fecda434f78e721977f33f52416aeec394c16b13ceeb23b837cf6ffb36294cc0b7042aff7f79fbe5fc938a94aa7a948226cc2bd0129e57641db4f9219ff2106e5431a06}
\pessHexLine{3d920191f324d927f2fe9005d1ac512d026df51e295096c49fe3c9d722aa1a7f73f2a8a0e340fa374a8b2d1737da9e838b93a25480935517bb35efae4121db37fc2f945c615ad5f401038a9337fefb98ff05504b0304140000000800000021008c38bb6c830c0000d524000026000000486973746f726963616c2f496e7465676572486561646c696e654275636b6574732e6c65616eb55a4f6fdcc615bfefa7}
\pessHexLine{783d1820238a96f6b8916c38aa8d186d5dc73650a0c266314bce8aa3e592eb1972b5529a5b10b4b7a268d0637a08d016e8bdf7f49be893f4bd374372b84b59b6d33876480e67dedfdffb33c355ab75a92bf85c99aad42a1179fc4a1a95d6f29958a9fc7a347a78f80b7802492e8ca1d7a045aab650692561516aa83209462665910a7d7db8d66a25215549a5ca020762785e19c8a5d848035999a72046894832}
\pessHexLine{994252d64505a2c021584b6d50008903395e63788a734015466a228473f1d680425a4b790d6591c8189e95795e5ea9e2624432aca430b546ba224db534066a5a5116124a9d2a9205d6a52a2aa9415420897e2e37328fe10dae66610ccc25521c092d61a38caa901aeb599429d22251493a48649e9b08ae5495e1203154ac6e0e75a12a5206455fd79595558fded612b993b148016dcd1bc3138d0456b252098a}
\pessHexLine{095728e6a15137c853156840b2973028737e5d942b85c4e7483b29c93a870f47855849b3168984974f5fbf8e9fa36217527f2e459aab427e56274b5999d148cce75a6ee00c2586c929dc7ef31dfcf76ff06bd2e2f69b1f46236455a3af3612de90a25799d47204f00790ab7575cd77e8bc050409536042210fcfb528d086412e171568759155f89a8884a3512a1790640abd1db4a310a0b50b7cfaac2cf3d08d}
\pessHexLine{a24c486c252aa454b1419976ec8823d8e0f411a805f05a74738163323712344f9cd1ebd8caca5cb55ce76894b377330feaf6852f478f4f23438dba33b50a16023987967ff3ba7d59e91adfd5a31186c0465492a8945aaeac21664e3092a9631e089877164109a0315b4f0f8c12a8439c7a4a220abcccad8cb595a511614e2e9e93d71241e01770f2e923773fe77bbdc89d77ca82a2cd34fadf7efb17f6ad353f}
\pessHexLine{bb3c21db269d9983a308cea7cebb887908b6b81a51847a240d34dc95040992f8180ee038029c3781241ebbb50b8e5b5efb1d336eae3d4908a7f882f923e759840a9214ade45504c7168ad9013259da096cc45c565062fca1148e193a6af9701c76ee0a960fc668c8a330e415014e8f910a5dc624b593d5a6a0015951efbecc7cb327f3b611dbda3420bb6d7d25c2704f8ded8e2616baa790ca44a5b2937c5755}
\pessHexLine{276ba3eab6539628383d7780c5b407746fc06bcd37c3e4b4842083a5b544e887d60482d6c84b542826e95097168c2ec7608ecbe04216528b5cdd60daa6d95dccdf485d92a508a2f46cea24c1052aa341a3566b38b76c221c9b76125aad0724ecd0d993b5b5d2122df4734a6b19ed48ebece9844079155cb612670a6fd5c9f8cb8c1e68fcd23d0cea621ddadafed2d34d59dd8ef12f9cf23cce6eeaf4d2260e07}
\pessHexLine{436f2dcdb6d9646ff45ecb900efbb661b619167e520a8d7c690959eb6009466db3cb4fa15cc90bc1737b4e76d66b0225aa3265a67ba6e675fa0aced768547a316d297724cb22bff6c0e3dcd24bcb539e3dbf9ed96429dfb2cc0f60cc72e395dffff81fab4f4649bb8946f5607c7a1442179e9776c02a4bb2c9b753e7027ac2ae6226dfceb86c66738207a6d7190438994d117ab7cd3a6b1993a15702f5707c7a}
\pessHexLine{49f17dfbed5fd9a1cdec289b4fef15f3f64f7f1f14d431222757e83d83dd453bd49985f149abb89874e30cd5769ca49d09ae253b4adb3681b5f60702d64cb1709d3ee17ed870a1a7a8696366d283abed0418f454aeb05add0fdecbf70c6ab91549c5de6a2b20b799816ee377d3442955bf0dc226d0137a0ee3aa7c21aafdd6c0d198e5954f26a3dba313dda3d8f2d3b08113187fa9636a165bfdc47a8d28cfab}
\pessHexLine{59857d89214021c7189f69d6ccc81c7b232a018c0c2ebfa7804d235aac4c67455914f202095b4f38b1d91f479d3f9ad5193aadb71cb9948bd9ba341d85234be104c5f5d7d7c582f70056171cb0d17fa7613010870d5343671ac659679e1a9def1b8be2a47ed0e8740a9bf6beb19dd5aa1e3249fd9e26d97c9c3defb2876dd1566b954bcf0093b6717f77eb713e6dba8e2a3ab2bdc57632d99a9dbe02f75b6baf}
\pessHexLine{6f70800a3adb6da989a8daf938ca7d4623184e304c243e6e7a0b438d040f712381ff786cec75146eb52bd89d73b7c6d36fa8d0f5d8bac21d58a10fc6e1275b832d5671516503218f0b7a31ef15ab42e55dc9762c6c9da13d27ea8f6bfdaaeea6445edb11a92ca2605bd5b9ad414d51dbd3b96dfbee89f67b8dc1ee93dc66a3de0b95d3b63658d4b425405107e1eef58b08394a512e73ee3b7e1372e5ef351883}
\pessHexLine{b3f69cd2eb380214d139e5007912347000f7a3b8db977070408220367e2687ed3600de5c5794b2a8df8ecd6c25f6b2b2868cc3606f6ce36ab347dfcb593465a7a5c8a80dda0ef9a5a9d956a34c46482822df379622d8183b82595e16e94c18537630db593fa5239b4378caf58a5c5dea546a6a7c92bc4ec99a6860ec7ba4a0f30df9b61679775c61f870a1c1ed1aa7092dd38f06eee44321d456f01e8e027724}
\pessHexLine{e58e35e2395f617f9836354487646a711f32dba8e9677e2ab1aa24fd76ab073d0e129e99b54cac72412f16edbaa688a3852ff4137dc1c66b321921de43d813adc5b57b37b36244def499c38bed8189f0c8027d2ffd103ea35e53154116d93553c7b3394f11e92b512cbd1d70af06fd76cdf14a8f5e019ad149011720ac843272fb5bdc116319b2670906a18b1b5df7e69276be332a51033bf856844bb4a1bf59}
\pessHexLine{e7fdea81bf5b6da6ce3622af69a77c57759950b1726497e4626e19b7e67c397d3c908e96fd6c84c4f67a461be5f8a63966691bc8a5ab1fed0cb7d64b66767e3f87edb49c7b2adafaf9011a8eb1fff80196835bdd0f55d0e69a86c1f48394dd5fbba7384d11de1ca80def33334200e3322fcb65bdfe95bca68c9488b5b7efdf0ceefbf7806a8ffc08677355782745c3d5d09e0ee2ccf818a1428624a6b77ffc07}
\pessHexLine{323ee17bda57df09dda55b3aee1d36d118f549dec10bb83d38c78d9dd043b8d5bb6d9ede4373cbb1b357b368637b2852c5a97cc06f0e70d3db00c4cb3d2d01ce0feb5c5533b5b0ee856c39f2769dbee256d0e5fdad86b3ccde7e9d097895aead73fe6b5bf05ef1569ebb05ff9304b8fc6e2a7121a9a261a9a78f11d27e6148d50673369640dc15975827a961adf32a1ed1578185a2437dfaa6418470b2dc3a0f}
\pessHexLine{8032cc466e31e2b8a6b61f19d4a6ac7a5f40bc82eadc47db1a95d2a1ce4b9afd2449d0183157ece7c4241cacb3ae0d1e76b9f3f3a0a3bd128b5c632c01080d1353b9ef15dc18f1963635979a49fa7e41e7efdda2731c9a3e0e43579b772a5e631b54edae72ba2b40e8c9f92ed845c3bca6aec4ed772a4d0f66241d9fdf559d3f40ce7ef5ee1a3b3afb1616d72e2f589cee9d7bb4e73ab8e0c77fdb258f707ab8}
\pessHexLine{db2a927b972796d02e293e37bafdfe9f591265cbdbefff15f56b9e7f6234b0ba13c4758bcbe9ce21d385ac9ee672f578461bd820999cd281949a9c2e77cfa506c4f215f4d4db3dede9b8270d77fe2e51626feb07049c955a4b8e2337f0cb36aa7e87f16660e74b65d3b0c0572b1b205fc3f90bf97b2a60ab290457064aaf4852f8d820ec055ef7198bc380ced0cee8e32006f9d30253045ee3970e6d9f61e558}
\pessHexLine{85362635e5790d6f10c95f0c846753807e23ccf2a550da969f808a4a0f3b5c5398d649f3864f6cd3b22d2ea9baa0ef88b7dffe795f329bc51af960cea4da9537140775b116c912aedafdb2a5d74eaa99722f919052c1e6903e3e82b5e28d4bdb9431eec9152de12d13a60301cc85c8e6c6ed30b5ac6a5d600713ddd049812b8154014347dff9f90bfa8e1a23ce554a874556922fb084f4db234aaf1f8f80ffab}
\pessHexLine{dbbd4dd2c4e98af0b46270967c9fcc8c5edce3b46937473ddbec927fefe436c862201f1383689f67e45536626c932f97e5336cec2a8d7da6adb86d9dacc41cf5a62ff9d8e7c8054102835d6239a64e0ff16dbf9abb4e81ab28c5b705387cb5ebcaaf2138a37a2ab458c90ab741d60ce8821b7265fc5a56e44bd338e219faf02ce680c36d8c7d72bc5e7338769b9b7ec822929f9365cee25599d6796d5e488764}
\pessHexLine{c2f833fb6aa1b4a9deb086dd3b5da248f8fa596cf212bdb142e6143938ce7b22bc625748ff1f472d30302408f1c0c377956e6440842aa12fb8da799b283a95659192d29abec2e5e67ab5027b7040429de324ea6b89d1f4b18db94eb0e618bf839695e5d85dc7103c43ea4daac61ec4ca41d4b85c1eb262f4e8cea0e8cf99b7847ee54002584d1b8dcfe2373c6e9f829b46c24fdc84103a3e166a2fe9f71d57ca}
\pessHexLine{b46d9e60819a5fa92cea3c6f8f34da7e8f7ed541fbe66b427f5aae90ea5af69a363b93b3ca4f459d43ef196662f2897bbc69230dad2eb715869e7098990d43cd8b484b23f2648807869cda11d83384b6ca2306a7edef05826017b9a185ea7930849fb0c34ce89dcfd14f6efc8f28b4d37710b71bda26477b6072476fdd7fc8907f4af40aefc9df6b8ddd8126b423244623894e7bd7ef5efe07504b0304140000}
\pessHexLine{00080000002100869eb1f5c4060000bb0f000024000000486973746f726963616c2f496e7465676572486561646c696e6544656e73652e6c65616e9557dd8edb4414bef7531ceeecd4ebee8605558b16a90b45455468557a57b5d1c49ec443ec7198196f9a5e4141a8dc21242e114820012fc343e449f8ce8c9d38215b60578ae3993967ceeff79da87ad91847f7b5a8d656d9ec63ede45c9a87521495d2f249}
\pessHexLine{69a42d9baa885438f85059d718958beaf0e8957079296d14dd3d798b3e94da4a9a1aa1f39256ca95b41446d4d24963296fea65eb644133d3d474a3ac9a56922aa9e7aeb419ddaf2a9a564dbe88ac7a292db5d0d468c96275a3a95d2ea5a169d3ea02cbe44aa90c1951a816b22777238d6bec52e492ae1f7cf6d9a195deb0a8594a4d87f6b7c55c3aba2d0074dc5dfaa0d1b9815f03c5d702165e29e3ca42ace9}
\pessHexLine{5add34ee7e9e4b6bbd45d7a66966d9872a77aad1c2ac43acae94a6c7d2aaa2951f895a559033aa960f852da3a89033724689ea03b1a458534d53e52c5dd0e69b1f13bab88c88e2731ad1bd537cbc3d3e3de567bc5205e21ece26cfc7589ab6f9423a56d269c0a9face59c2cf77cf47f178a4f1f67c9c60053a89c6cfa73e2a577c58d31d3ae3f49ef81479836821d73625a5f3aa2d949e53ab6deb7d9db5fd26}
\pessHexLine{e74f38aa1beb902d65a9167a8d8cada2021f96389d0e21cbe8c18df409a5bc6c1412d8c0ed6dfc21a8742111e0426a17f624c9177c994f3c5e1b236b62ad93fc68a4bc5356d4cb0a99ebf6e2503b3eb4beece0688d080c5e28de99e1df37dffdb64bc8ee964b9aae7145337502e9dcfcfcc7b2b1e972f3ea2bfe78b5f9f94f3ed25ac1e50e291c2dc58d24c7cb0557c1c4db1e62fe6ff64dfc3f6e20be813f5e}
\pessHexLine{f50a4b038fc7cf6f931cf15ecca9be3b3e19263838763e3a487bef57afbd84f6ad3e2f128a6b5fa4567a52c98951f3d2519691576056f474f3edf7307b351145911282baa2f3cb31ea73ba46107255c89406479e7939f942e48e3e152ee365a8e547501d6fe512ffdddb88fb83f35c0813f962090041d1e8bdac96e57bd4d4722e12dc21964b349dcb1c30cbe2bdb0403c000c169ff6a94e610feac03e6aac4d}
\pessHexLine{8d400363f1d95698cdc309368f1fde3c6c022b73efc4842e29be773af21d3a3aeccfd161778e7c6f8e8e7726ffc5b7a678745b8293904c32e8d5ce26cedf849763b6bf6e2bb63f3c660e3ba549425026f20b1f60964da2484ca746def8302b6eb5aec7e29564bfb9e71e812bba4585d78fd420fcdda92ca03e234bd221d95158ce829fa4b21b51f55787de3f7e630045a54134b6bf2cc972610a3aa1f81f1baa}
\pessHexLine{167349f192b1fa13b9de6e0491007a4f18983ab40fed0a0b005e80699496e7324624b0e35c814e4f98bdc83ad3e6ae35804a4f59f62272ab866a296c6b40815d4579000456360628caa460996c0528cee642a74116c70df0cf29668e947723a1d9864ae5ca318e9eb01a0f80a8ba25a894f101c7d11168346874120112954170d734c7ba25c1fcac61431ad9260074c7dbf806cf249be9fb40ccf002e96aa0cc}
\pessHexLine{c224b8a749a3c3f66098597fd291fb64c0fec352d9cb99afc79895e2421c79fd2529782e2a18238b276c392432271632d44112b0517139a13412b4175bd1299a2903890bee92555f674c835cefef9ea3dfb64d856ed1a3ae9856b613b712b92efe290fb13d743caaf2dcab8c773ad1b91dfb5440f6d27761df09bdf2ed76d1c357f06cbbbee0f59ebdb662fccdb675e6cb6d800725006e9fb8766e78959bd75f}
\pessHexLine{13a2a806c106cb7a670ee2dc89a51df2b02d576ccbacd510b87c9f62616a360937169dce2e8f2ac9669570d748e240ba42817a8a7881c4fa3922dee9ba62a13067ae698124b75acd1a533f8250ec41a4448c99a10f643c4cf3a94532b8ab59f4a696ca17c45fbfb2ab07d7b0160ec8cb7407af33a5952df9244b669893164388b049581f27d9194acf824ae82594fcbed5f0121b9bd7afa9471bcbbb581d1f5d}
\pessHexLine{c5d9ef7ee9767fa7c13d7eeff260653c70f1017be8c7c8fbd51cf8e3cafab1fc5cfa0913008681b908ef3ef00808ea343e630e3abb5362c2643e3b5e50a09f10eca8a79c8bcd373f2577dff665b27f25229f75c31f2c621f622e2b8e514a0fb200a9682c8e132f26dedf5390fd0f6c53b73408dfe270ce3a5ef34391fec23ecd07594eff4f527d5f6f35c3f777469e22ab663ee6082e1244c633347fdf4e496f}
\pessHexLine{6c703f9c84df2e1738c5feed9cda0d4d9e7ab3ac17081db523519f12bc0cd1ef0d7d7b38c009cff6dd7c1458a91738db9d9af2299529fbc86d4737c6ea4ee984ef49d95ef945b0976783304e85996d3841794b9f75e356ef96f92f2e0d006d30d521463ce17bab19e6b657ef8ddf229da679377633730a20d2240cdaccaf80270f59fba0790b6476599b74c930dec50ee4e26ea6cf32868298998fe312d03fcc}
\pessHexLine{e9818d02a9b09161a0858d5e5dca966e7fb76499b73a8af053e70d3f62ff06504b030414000000080000002100146d452bec050000ee0e000024000000486973746f726963616c2f496e7465676572486561646c696e654c696674732e6c65616ea5574b6f1c4510beefaf280e88d9783d26395a315240b682c8c3c24848b1ac55ef4cef4ecb33ddbbdd33fb4840e21045e1861088632e39c0efe09ff897f055}
\pessHexLine{77cfecc38f04f061dd8faaeaeaaaefabae51d5d4d89a1e2b571bab3251a65feb5a4ea47d2c455e2a2dbf9599994bbbeaf50ef63fa14734b572ac9694094d234956e64d26735a4835296a1aadba911c1b2ba92e245552b80682fb563a9537b2571a73d94c53faae508eed3969e7d279d928424693e453094e4d94162555c25d0e48e89c46a6d1b917ef89ac6eb0a79b6a242d9931a9e03cd5c24e640debc239b8}
\pessHexLine{571b6f3d5759ad8c167695d2fe414f8b4abaa9c8249d1e9f9ded5efc891ad7aed73353a9e954cd4dfd28cba4735ef6d41a336e15e8d688e5721c2344c98c0ee9eaf5ef7d4a160ec327087898afc77478d4235ab8b412534ac68da6051d7d819f4f69d6eff5a656cd45ed638ad0562497eccfb0b6423b9fc45733aa4887737ea4f367f285b4866617949492972b3a220d0704c6274a637ef5e6577af1d4e46c9f}
\pessHexLine{f0978ce296dedca2c421526cf7ed4fa4900452b034a244a59980ebb0dec73dbc85533195f64c55d3529e09feb5e94871c48fbdb7d03dfaa00c9c80f915ecb96604fb1a23b944ae29337a621fd9090d7d7ce4b22676adcfe0dc079e24956671500081313a544b186822060480b47a1950e9c2c9b401c19c0fc5646a0deb2a3d19005059d9e4187a25954b5dab3178c23862c0f16abd30142e40593392ce83abcd}
\pessHexLine{9236b612a57a29f36174690d85cd1401156607181f15d02452e67bcf3bb67e78c4298bb89b014fb4b747ddd438e4eac89bfeefc6176e6fcf1b6a139515424fe4ffb0e7313f644f4d1cb39b34846dbba0f3ab37bff8c8f0d6504cc1c9fc025b1895abeb444850871cbc6050a32220c26aed6392b4eedfc8b3feb94ae7a2bc402a5af88768756a51e0b3f614816a052fcebd7fe0c2a42e86b07c01d8316e54aadc}
\pessHexLine{93babfb6c7b886daa6166ad571292b561bb054aa45fd15a835ac0ceed961c9c952663590d496c9dbab4a32eae65f1a53b6687a26ea14f68f674042d29a3b6baa2dbcf469e4fadbdbb0ce6b6dba9586b0a7003626524bcb10e7dbe2d885aa0bc8fc405a951c573b2efd14e4c5266ba802ebde1fd40fe93694aea9758a23968a5a9dde5a8de5c6a27492554356cec395061bf7e87252c05aa757dbe6e3d4120e1f}
\pessHexLine{52c26941081748662af21c8590edf5d789e2c7ea9624ed903c5962fa14e2a742d9364bade68cd15996dfc8d54e7e924d3ad3929972834e386db94e1b33097cc0de20fc630e15622ea98017c0dc074f628af02b1244e3017ef130b2e41a467d055aa6f763a86ed8671be98396172d9de2fe8098fb7862b7381113d2bd079ec5f310674e65323fbc7afd1e25a45827a56d25865384fa4359596da485fefee35a8a}
\pessHexLine{500154ee37ef8a57d25d12b15be126bfed2887a377c4da74357a6cca7c2d1d33b809aec1e6e462bbb2441cef96a575404a7438c30cdd54cdd1b05d3c0a0ecde7f49066fddbdfa584b51db11e2aea660c52d7547b5b71e095fe016a6bf483ae7e7e1fd987ca1fd77ce5efc6f7bb28047ce29472b76fe2766481dfb7ebd7ad74032c3df4780ceaed0bb0a062e1a766540b743857effe9c0f86035499ab777fb174}
\pessHexLine{785e42114e11c4281e1a8f96f8658d47aa986dd0e62884313a7e171838545e955ab816738fd5eee4f0b0f9c3e7fd54960a75b9f02099f7fdc8f0e83a516ecc73a448117aa3e73af6d7a15f0f5dfc2074c5cdb4e48e46e28594d925a171f7ebb1b90edd3af750ae276aaa0c1260b4f4350e04841f5639bc0478f9f9ab2057399b1299352ef4f45353aeb4a99428e16d25f4ca476cbb4b6abf11860e26860b632f}
\pessHexLine{e9d5140dea4e2f8b4a9c9c708b2a2a056390887debbf806f823612effee126984bc94d222773237fddce7c7bc7ac77dacf8c8882960e8df31c98bb16f8b134f24753d2c5c8d1091f0aebc1a3680c2c79b04190e45686f4e91e2e730faafd1db2f034e9421a3c3bb9139bde83d8e67c2499f9ae70b53b34ebb8104a4a807ba870db85c93bb48bd7adb9e54eed8200b722eb9aff22f51d5e7c859b129c1bf23feb}
\pessHexLine{3f3841cb0c2f30f873c7d7dc3f504b030414000000080000002100c61feb3dfb050000d30f000024000000486973746f726963616c2f496e7465676572486561646c696e654d61736b732e6c65616e9557cb8edb3614ddfb2b6e7612e051ba36e006937406099a3441663930048d44d94cf4f090942d35cd2e0826bbb640d7e92240da2fe8be3f907ff097f4909428c9636752782189f77d79ee21cdf3752914}
\pessHexLine{9d1651d6482e832785624b262e94a862550936e156e1c5d9c545f02812a27954f6ab8fb954a5e07194052f99e449c5cea39c67cd0fac906c32b97f728f9e0bbee4f04ebc48584d922949519150c61513582e4502b1684e5e9e3ea33c92afe9356b249505a9152319e50c96eb4a0574727f52e053aea398d97cda641fb328c978c19ec15a4eca352b48c67824f4902f9faf110649b682fdfae805df94ea348e99}
\pessHexLine{9434aac1847821ca32ede2505f3f4a3ba147a54d5e3189ccc56b04845b9dafc91d42d894a9f93035505cb234e531678592a6a084a5b42e2557bc2c247939cd68f7ee0f9fbc1a6fba1e1fcf738e6e2af2f0a41c0bf309b56b4155f04d90f20cbda4b42a88d3fc7baa2f79b089b2c5bdc9642df806f9918ea39bfb3ca5376d90b7e4c95bcefd36ac0df214db1b94e979419e739eb098278c3cbebbb991bedf8740}
\pessHexLine{95e84cde97139addbc335c5f7e8e06d81ca53f87f29cae1a64c16a451c4f09d0d1a5539f5adde992a9b38ce5f7424816b7d3d15a611f63904edf622f0332665407782ed56aae9bdcb5cb1be657fbf3dae525ab2ba928c79b6029e04767d7811211141f84e4b9de8548108650ab8ab4cc92d631bea3f51a308bcb62294ec5b2ef364468f7b1b2efa857b28cc50a501c54bab58d4701bbf7bfb7004b476b0fcb32}
\pessHexLine{43d10847cec345950fcaa0ad3ffc4afdf9eee637e253e229a58006e243072f2c938cbe735dc2d863d29039226db95a61e917fa99895283c9d63608b8306259c531d4f94aeb882d5df6cdd4a2e9dee7c07eca57535415c82a0ff56c1885035d02c7dc82e7a12e1d84ace9d25af3c68facd96f518f600f330836d89234213ef9ae272d109c0b87085d6b57cdc2edbdf1b3b09c735647b1a2682918cbc1221dbdc4}
\pessHexLine{659671a9bbcc6a436569290c4099269d9ea634f3423489b2cc31300c954941122baa5cd325e073d518c7896672bae242ad92a801afae5852654c18f6eaba696386a6075f6fa8ed9d2a55949dd944bb2ef93407a9689694e396fa411c89844e8c2591774489e7d112b474785b3a27dd06aca20d28d958ccccc6765c3adeeee1b67711ec5ecd0f25e1dc5bceaacd1bc65b9ac3065dd7dffffe4382170af85fb515}
\pessHexLine{95572a428cddc7bfe4349c8a34db7dfc5bbb6ad3ca591e9ad001b0d0d93003032332894026c8c39e59c4d824177e17711cd01a1f702f741223be9b0eb44c7fc2e91ea1d6ad5372e123aa242f96e3ec68e5a3acaef58265bac21637263cd013c6659e574adb7ae96cee80e12d67f323fb4ade97f7b3b92dd756eb7d79379bebd36a3303e2348178faed137487fbec9d5785a1a5e0294bd59362c38464012f5e61}
\pessHexLine{f638321c9f62ad6bed36c4cff0122e0548e3a748a1c857b642f21caf6cfd769c4d710b8a942e7ad2351fef816cf2dc0ef5e9607e31d0289c27c3b15c222349091638921edea434a35a97593361d715c6d9ab0a81198d59e21386bed223de320158518e06d7ec651ffbebb3fba6a6a63d32dfda7eacf4115ae32270702421d7facd7179c18cfd873f9bb6c1ec5a5f080e336b7d0403d4384a1e22175e87df0ded}
\pessHexLine{6e3e53c7c8fb87fac1f5c61ff345568fee0856f835c4d7ced2f4e17f5836fda50213a961072a06e6f0ed79fb0388c47c03a6f6f6e179ee4ad11e462be677b23de306b981dba60f423b9df64ab20fed16cabbf7bfba83734ae3af0349dd5ad4c1166e04d8757ba21571890b25962a87d4130bf175c4853dcad6a234930990a6a2c425334a121c52dc5eccc7a066c6e100d6de569fc01a33ee54577be7fa56b6bb}
\pessHexLine{e3602901203584658b1119e8fb9c9c8f3e5507c14cdff5f4fe7ecbd5b93368bec540b50635807c43ed40a1300debe6c09a192bf3e6c60692c1106da50d6c001eafa2c21d6e240ff86b45eab848776ca0f599c2118aef3caca6776b3c081d5271aa591c99e970c3b1f7ef431e9b8cc1a4f77b0f0aef34f7fca0fbbe0d6aa7b62c302697a33b7efb7f646127dadd56fa13a1458e7f3b19376f180a27de3754b614}
\pessHexLine{fd978be11677fc0ff07f504b030414000000080000002100c84402ce86060000a011000027000000486973746f726963616c2f496e7465676572486561646c696e654f726967696e616c2e6c65616ee557dd6edc4414bedfa7385cd54e1c37592a2e42036ada44ad286ad4f60e116bd69e8d87b5c78b679cdd0d422a29aa9a3b84c4256a252a159e807b1e8087d827e13b637bb3de6e5a848a84c44672d633e7}
\pessHexLine{7c73fee63b67553e2e4a4bb7b4c8664699f09eb6f2449677a54832a5e5eda2943d55cbdc55c616a58a45b62af5b93023f36eb13b521bd9eb5ddffa800ecb22279b4a82e489c2e13491ea24b5866c41822a2387554671a1e3525a49096bd248ce48e8c4e99562d24bf0a0588ca9d058139605029a289b3a91b8c832651436131917892c494ec7a5344626ac91292b4b1c9cb3f161ef3134a0aab14fc3a274088d}
\pessHexLine{197cae32d08667525b25b28fb18d15c8203e396f0a2a6552c516c7053d5d58184a0848267368085e6e4cd4c5c4d02455714ab9cc07b0aa18bac3862257d98c4c15c7522626a4adeb3d2d7269c622967474f0e8d16a3c1f34b1ebf58ab1d4d4ec3eb225eca84ad92e7c06f39baf47b2ccabc69c15b0fd2a3991b683d46e3d4e11b5b4c8125a97503a52a785bd05ab11b987d2a8a49287ce971aec488c65b9af4a}
\pessHexLine{9b2662464e655f61b954b9bc2b4c4ab79b2cd768ab66091ba7d2f47a6dac33519ec828c677fa46d32ecdbfffe95bf204be1d0255d3fcd98fbce69337468d2920eea2a62c122d36776ef68fb5df237c3c87833dcfeb1f0f9ceffb0ae5a77759198f57fe717f03e2749312e45d6824c16b8bd433a8749491f04943cea75d073a7ffe94f2f9c52bbdb913b897496356de9a552fd7f5883dbe386e0b42465af29c0f}
\pessHexLine{7ee0d088322ca15a76f7e83e4c088be1a1a649b3e7cd9f3fa129e09e93d2e30a464d0ca33fa1d9eae2747ef172e68e1973aab81e803add5b7e73fb0d34b506b262f395415fd3a9c82a895af75a017f6f7569e6fb2cda5ab98df8d945fdb848006765e5e2d5daca0ae5d415d5c42c4376ca2534822f9901cac484a6ca43a3ce90a85224aa32b7c10dde202be2119f03c3965ec8eb18e1b3150bff6d894bceda7a}
\pessHexLine{0518a918cc20560cac40aae62f7ecd83340f2641ed7d9036ffa340cccfbfe3c7f9fcc56f5073d06bc835aceb79807b5cce22535465ccd16c6b77a538fdbafc0156ca2110960c18561ae5b0f7499b3b6f1d4787e3c228befd1cb0a91f7c1ad5a50618af32629049178b70073bb03b60868d9861c310af10fde37714962d0b1c954e5114e90cb7633824a4413aa4cbc0a41c807411005a6b0f936f7449d413467d}
\pessHexLine{03534e456ca9092d45f8636c7e9cd726d5021e33bfd251533591fbe334f0e3dc0f6d29b489e4d75784a6568bea4be6739bdaa207fab21975d9dae5616bc10c0d79f3cea0a874026e689b57af6e5ee83d92294f5be40ef4acb9675c7adec0aeb6c390ee21ef7509f46088eb392e32a4abd61e6e839c29201ae23a713d042140151543d748de64cfc8d5f8ff9b43792f7577baa1055cf54cea139b2e09242cc07c}
\pessHexLine{a29cc0d2ce88775a025aa85e4544a98fb33aa4b350f11b50666f2b0d4765d7bda8c035fe2397c73bca8d17e0897020320e66f218c288a809ad18495221c818494b48f9b447bad03258203f65f2564bc09072ccbba2de98142cb8903ddd674f996114338c27ca9c1d863f4983da58adfc7098097b04eb3afa192a1408b99ac2665777de25da3eabd553e38c46b0bfd20a13587e1f4a2e995ebab9e3337bafe8b8}
\pessHexLine{0a66a991df39ad18b5e66248b3f0f8cf5fd8e195831887c37276e92a4a1aacaa3093409675c31d1f82de52a3f4ebf53e38122136052ee2d95273e2cf19b63a1dd8b5bcb3b0bf7615b2172f9bddd79d067de68ee8aef43b8e1eb09fae0fdeca4e401d36cd1fcaafa42b9310b43d9649fdee1280b078fd0d6f677b1b8fcd14a3d7fdc25c51b8fe4613f4c5795e1f17fa67fffa87ae68ba87220761cb39072bd170}
\pessHexLine{730ac72ca083b0befb7cf511375ef49df7dbf5d55e4dc6fb49c7629a6963bd78edaf9d6920f6e65403e1ce5cc39f918bc4d2a8b09e02de3532646a68312f0c03f3ef4c0a5711602a4ed1b7ae317df78f2fa9e8b8efdcfae806a81be5021a6e487ce3ed23dac24f22831f3e023fb1d010bfc0fce98eadd15d770de6cf7e2070e0e4ad439fb764adbf17d1107eb643e5dfe8dfa199e5f997e8dd4a9fd0b075d7ac}
\pessHexLine{7177633572eb2270c345c07bc7940acdff7014cc7b1c1beb6930611f9d8b78a9e7c2ba1174cadd758800753a080ccf46019829889aa99067b6e814331066cf682c4a4c36f8596edc6d6abb0a8ad45ceb18bf0489111678b53db5098ef453653b469c05f2eb209d06e92c4057e401aa31c099b45e27d5412affc1f4aa653bbbd683697b3cdff47a7c456762e05e4fe2ecb7feb4ff0b504b030414000000080000}
\pessHexLine{0021003ec9d98e75060000d411000026000000486973746f726963616c2f496e7465676572486561646c696e6550616464696e672e6c65616ee5584b6fdb4610beeb574c4f155599491cc707376e11a7365220088cda408106b6b02257e2d6e4aecc5d5ab64f051a14ceb5408f457a28d0f66fe997746676f9b04c3b39f5521f2c6a39f3cdfbb152c5c2940e5e29eb4ca91291c7df6a27e7b27c25459a2b2dbf}
\pessHexLine{91daca81ba437628d254a6fcf645b1c8d5ec6a3078b4f1191c9742db992cc165126c21f27c23452ea113098b52ced4254c4da55370864944e22a91c35469515e6d2c1875a0bc0eb0308b2a174e190d8258903e25896005ca94e5e7162e9455d31ccf4bb1448252dacce4690c1b8f065a14d22e040a3edc3f3a5a378c0c507a3e300ba961eddd5e95cea55b3f3daed1a1cf47d0f188073d5417c6bd4812692d7c}
\pessHexLine{27ad4a2b79200a955f21e94296478a6c38f296b08a87a531b3f81b9590c5e80e60b03da5e1a5d149295d88063a7a0382fea0e88db0d2b27b74554c11cdcca010f6ccc2f40a8483c258076ea9d0154414e2904b3d77d9609157c8bb34311c67ec592430f9953685c2c01455ee14c617418517918b722edba04e31e04906b69acd10dfb2e791cc94b2001fce494921b430d4700e3bb07af75b04c3a5c5c7d70812}
\pessHexLine{bea33278b0b4b1d70a56efff041d0d00ff869c46f876b879da1044a79bf01c369f6dc308364f35fec7b7538edb9e7216794f3703fb41239455f7406ba42cef20821d66c931f805ececc2d05b807ac17914247bd0cdd3a266dbdec207923fd25f3c89f8d96b7400ab9bbf98bc6518dd277c0d65ab45c17354657a854899b8909060fd383a0aeef5df4945a42897f056e945e5fcf109859f9f5a6e399bb10f46c3}
\pessHexLine{c69b2811f518913b6b5d46ad3d280a4b3e614b26805e797a97d7ab08259594a723a0e1f6568d1368de08172fcc7292cb89ff98391822a329e45c44b0d90899dc4664ddedb9ef1d1cc1bed8749dd91a3042478e7adc7edb2ed677cdb0d15ac6dd63808f40ab7b8f6f7de0d7c1b0ba0805e2f801256aee67dbf71812d57a111ceae53f50af89efc008d5aa764fdca3079c7437ae7570e689d1f392d20e3b8a96b0}
\pessHexLine{faf0778851ec6810c0b05f2d2ec4680c5f4f561ffe41f6f5307c52fca27e7543c1ad092ed53c638778f55a7fdc1585b83dc21e74c56d6177acae85f77b23280cfe7527b73c5b531d98f68fa9e7b1aa7c9cca44a5d4d07cd66f45f837e8c76251beff615fe40972dc8edfc2a438684b04c426ae1ca4d8fcb57061a834631592cc586cd495a5c963747e45ad1e70259823790ea92a704075c775a8519f6d346194}
\pessHexLine{05915b03f34a6082388922a436d53c6b867e62f25c110852ce1c6d017ed2f54d9656b3ee7079fb46fe204b03e727ffe99c29655a2592bad3eae62710f8ff06058df1e93976284ff39109e4d7a0fd4bde1910909786ef25e5017e3fdfd93d8f1032eacea9eb7612d433003a11d370dd35f513057406d7bd507d4b502c3df2f5ed89151680766485038a19ea4c31f1be0f9da1e6cb78cc2d95cb949e0468dd3b94}
\pessHexLine{91d363c64fea076ac7f212139cba52e6c6885637a590ee01126b83b1200430a29ec4157254f1f636c68dc9fc28792da3bdb5c9f7b048f955ab4e795a44791b4dc482faa22c0761d7f5bb95575e5ee20a48e5e2623834563945f32da32d1bcb0e83214ab41f3173249eca19663d6250f59445ef8e55e9ff590d78307256234f8d612a725a4bd3633cc761772b559c3893a0e20b91a3134a912ab59e4da0229c09}
\pessHexLine{da68f9d112a31719a7796e92b34e71346f537a5b8bb96e8ecfe8d85f606c5b51d7b1ad8ad8aa6be955abec4b4c9f2c4219c3be12f4e6af6e7e063447751c9082f233f4ba6b6fe01a87a2263df6488f19a68d82ddaf60887945759b2180470c9e55513cc33bd821bab5c3bc4fccaea41b0297ce1e9c358beeceeaddefd1a3a7ac85bf20e6732c199715afc512cdf437a2fd4e8f412ed23e1befc74be9879ec591}
\pessHexLine{87e6afdefff11856bffcca965663bce9a47895c23b4923b621dde5cf8a609b0a3d3279c555cbd455744be6196bc84690af756f30ea3e764f1e3c9405dcc2ea85d557592381763fec69389c7930f3fec7f4def743852c0778f11bf28a865f9a3c7a28bc8db6014cf01dc6a7d38435b135c393966a4a542a56f6b5e343ba4250b708a0139233266de5f9fabe7ec20ca9c5ab2caf03f096f53cf9d2bf6ffbffa798}
\pessHexLine{d449fbba722a6ace136aa4ac36154323bb1912979d9bdaa45b2b6bc3a5ee4d7ef9640f98a913a8120d083b3667d8f8d985e429c4aac784ffcd8153285babce076ab316e7336012224bae089535acaca09f2ee218954133baf38a89c7acd4988609fb208e793249847be8178d7f01504b0304140000000800000021005f0201585d0f0000a035000026000000486973746f726963616c2f496e74656765724865}
\pessHexLine{61646c696e655072696d6172792e6c65616ecd5bdd8edcb615be9fa760ef345e59b1dd046827de1a76622041ebc6c8bae885311d70469c95321a492b6966252317bd080aa75745d1a2970e0a034d9e20f7e99bec93f4fc9014f533bbb34e1b140976248a3c3c3cfcce2fe9789b6745253e89cb2a2be2954c824fd34a9dabe21325c3244ed593dd6aa3aa721273c7e74fcfce823378fa282babc9e4bdbb3f131f}
\pessHexLine{45b23857a1c88b782b8b46e4f13eab449c86aa0ec419905502489fc7a94ca035df5522cfcab88ab3b48477214599cba25493ac08a10f10286418d7a22a6225641a8a42e1e35e892a52629515852af32c85bee7622bcb4d29d645b61559aac43a91959045219b60f2797c1e5577abec6ea2d6c84da90a9c529cc77b55122955cb5505d47320a8d24a56f045646bfa6619ae0aa50271f7bd492ab730af5c291641}
\pessHexLine{4f4acf79ed934996ab548c8b503c47c13c5ead5409cf3257c593b8a8a2503644f27991656b4317257b577c066bdaa531084c15621f83d050cc322e904d16e54a2549e9c3cb2ad9914890fb35b3aeca8a580fd55a94bbedaf552366e237b0d3e2eaabbf8bab3ffd553c03f9d10336fcfb1ff83311e24b71399b5d02d5e56cb62cc5e9afa04d884455a292712266a786da652996257df4bc782d9638792a2e854a}
\pessHexLine{4a25ee4dc5090d08eefbfcfbe0e4fe94c82f7cb100b2c2bbe743cb04460148b69aea622f939d121e106fb99d0aaf8657e4770abf5ecb403d0dee0be048256a05e239db6da915b95c36301be070b7a29d87e67395aa4226f12b94542d2ee32a2286525816f053ac137a5d21342f71401c61fb4a96aa6cfb0f46d8314b41f21225680b203269c44be6d477f8f3e3683e58f465566c6eb3e607e2eaebb7f01c242a}
\pessHexLine{3dafa293fb3fd18269657a51f3434b97b687d89538335005a0101041132b9924c3b5862aaf2268a2b7998528f5b0387d8146c1012a20e9e59ca014a86d5e35fe3d4658b65efba29ecdea51f81a1e80059ed583fe004e5197b6ef06b5c5457a6d3f65a0774c056c8aa600dd0187486776f5d5dba9063eeb06f4071dd02a801d1f9c6013a983c581e6e900107812a06e04e4d5b6870608cf35581a8ea94b0318af}
\pessHexLine{450c7d3ef9f9f44e6d9a462054f72084d4fa206248e889e72d9e6a1c4d7822d62209e695e688adc09d0f1d79b314acd01d75d2d3f82c7ceae7a314f4121638b3ff5b5905db5db22877ab158334dbaa73c946f5b1b8d829f032ab48ad36ec09caf83c05cb5ac8f45c89a55aa3cb820972d0586352d10505e2053c25121c5f15815f1060ec0bc98e0c78ca2ea96704561f0d32d9717440e40951247b5594d0d927}
\pessHexLine{af466e0abc8f0cad8d3e076c7949bc8d0da8cc5e03dc08f908045949787b4ca379e7bd3d757c8b5af3594edb46fac26a0242c51d5d8b7b0480bdb87afd2ffc8b60a0b9345ec1725b80a759a87033d619ad8a99d9075506821515030dfb04f7830701aef751b084550a6fbd4b458c9840365fc63c62fe68ea134940fcfbb8e5e41e8040aa3ae61f96afd1ffa364c0eca12c5d3215b124f6461118fd1f58c83b10}
\pessHexLine{83a1089a324f60f4c30f0dc05918c421986f0876f6b2a298c432af0d8266df30beb14f113e6e6076ea302525d01f99e9775e23fd0dcaf895220b805c384d1bd72ea1bb34a200c74994081fde867b9c023ac88fd31ec2c0f923bd63a3f3550eb5c3c25c360bf629112ee21ec84003119e1c1842cf1fbe17c525e879a516ea6241c15bb4077deabccf5bc3b159663b801e4c1d6d820a54b85c24b0076802926a81}
\pessHexLine{2c2ec0f7ae9965c7e07ca1c7595c3f140fc41fdc950149a090ad6152fa0b54970d5b92e9f513e002345cf46e2ce83fcd2b4fcd6bb0825117e8e3790f4ef7f46d4414eaa22b0aaf8c404137a7661196c1b9de58c6ae0cf57440925b80100fbdfafa9bfee0f9c4e908c2a78e9a35ecee741cd503f2c4a0e016f84721391529cb9d3db930081568280e40cbd752a6115da5c5d066d2d3cef1c0a3ef493dd7cd0ef5}
\pessHexLine{90394eb215f679fd47b0770f8575a1bed59a9318f4e614bebc8487034b06675c52bc8a3fadfa1a07eeb61b373ea6bc5e37877921970910a2348c63170c6ca62ff7c0d07fc1c3fb768bfd91796ff2ffa8718e6101870f4832e1ba0e1e39664409df2395c356477353555737c8fe7e47fa76d564e9d2aac86060143b1a82012b825c8f8591f8e4c518135ab03b7cf117c31b28493c9f1e8a54dcac664c62fe5915}
\pessHexLine{062f209c7826f30064fb3451db47da6eccad3971fc0b5a12cfc927c0127052e0a3b417249f31e3e20042d4ad89e17d519461f492a8d6218004d545c7a4800189941fb57685e9a056ac329068d18520b04751c737a0de1723bb6da93b16afc0145e9bb803bc21c13d1700d4c5d4ef0c8c20f69b94550140df0137cf41f6c055282e23552898cd71d3f0e6441bf0663c317ee85b00ce63722677b33999b533bb11}
\pessHexLine{59c2ce1445c17aaedb341fa7f891545fb757a389cb3d4e59bcab37df427f9f1a7dcc36402baa8c78be7af39d8fc986d593937e0e8041182e29c9b2cd2e876d7378ee58ae530a51f380259707cc431ed03399a5d6e43231d88d230c6edf365a46b48c71bfc9f6698fe07148ad9b419b60a7ca8e7de3da8e6bf6a933c9cb08a6b52d237c1fc8c77f0ce7366537469dc24f186703df20102d239ac4919ce8f97bf3}
\pessHexLine{0e923e77f6f79dd4ef64bc4b1bd239d99b9ba8f6bc9486a3630535436825d204cb7be85a280f3babb25c97f4d05cc42538230842e2aa14ebb88085ed5275b1938958c66d198b5a9e609f595b14b00f4fb22c71ab032fe7b63c006680b20d6ca6ba802f9ad9aca1920504bff569d3a6409d2cbf9d1144de94c6e5724e6fd3786ce320792de1c7ef17ba6cabdd5e4bd7d4bb6ad1b8d51e675ed130ec43b58a43ec}
\pessHexLine{79da4cc73c79d791370337cebea071721a3b89e3b625106abdb61973a812d4a1e014831aecd2f53ff2743936b50f9ea453116b25c3d0bf5e300cf1faba3ad8ff9d60348806e2d1ed3af6965d2139b5b4a6dbb1d78f8df94aa6611c62683eb01d3dfbee16199dfac173ac33f73dd668550c3f4431698bb67f6001a9206692baadac5611f6011cb7c2c7b81e95832a015c17c32eb64c4ca161e316f03874e82040}
\pessHexLine{97bdd03400714a5c8930692351f06abf9976e843d76ef1cd0aeb60f1b96ff81da13107adbc61ecd0fed79d807ddc8175c225481aa8a8a287082eae343d7b35bad6e958b664f9eb06a46037ff2228c2ea868707e22d8ab420b5f2ad7b4778338a8f5cd598963133f3b10d39d211bfc37ef44be8aee3b3f6e4175d0f280fd428e9e3b2d580f623caa57b5a6194626c736c0ecb297868fb7ca84b985c1550781ab5}
\pessHexLine{88010e519b17851ddd600e8c820c09919120474b8a7e839198f5eaf0e376423bdd56a95d87ebeab1f6ad9d3dca75b1976d05f957d7b8729e48f8f7f473d7fd5a83e2f87053f06fd7c9135937aecfa734a113aed14f87650d4be01a03516561361a9475661f4211c7b9d601df8335e8d2192cf311eb7d4debfe1f9b8db1a0821675edb151cd7d5acfe8e0daaedc27b1b4abe23a7ddfeece1dcf7a9bc5deca36b6}
\pessHexLine{e6a71b75c822698e4a578edb55fe3bc855701676a77d48b1b100684e86a03b68048798f39e754aca51a44b25f5d5ebd7d8dbb7b11258bf67b7c3e8b5e9c4b3935f4eef1076af09c546e1a4ebeb8683f935d8e23484ca45b0b27aac3c1455e68c894111112ea077e3166c9af974da3b96eaf91cbd1f3741da3d7712c383a7b620d99a607a754ea43e2e201392e117720528670b8e8116449ceb4a1500de028fa1}
\pessHexLine{02f15482616c8ffd455cda4b0159ba523649daa5f1c54eb55879db1ea4e2cbd056439ea4cf4d5fd6baa59e3bc6bb397490aa67f2a8c3d486625603d9bcb20e021d6d6ddbcb0016ea4cc804fc0ecee954cbd3f3704a7b2a6e38b1bcc15cd5bd53eef2e673fd4634cee1360381791aa2c0c4e9f07c5e3c2ece85f7c3f7582d8ca3c172b7f0d85fad7b9ab7079d75d77e1f36f26fd48a837ed2a58fa62cb0cf4e26}
\pessHexLine{b25bc21aea0f4deea2e543e28185b28664c5429665b66a93997e2aa387f593422d31d40580fb406811be032c50312f63ccc381201aab1fbe9f5a1be74ab2dbf321f63b4ea22e97f3dbcab63ff88094b325a8482aaede7c1bd57e545dbdf90e792349e69a6d126700d4a2f288ade9ec4827958caade0674c0dda9a7c2960c5998db40a350e0dd1532fd68e1336960dc7ee6bafb2b11bdb24dda9863765f3f6cfa}
\pessHexLine{e76d40cb8b6ac76ac346da2a314cc78bedc00be5e1798e722dc4ab2909e9d5947603c1fd65b4b54460d15c29042e461bcd8922f0e21d903f9da8c2bab6ba8abaca12cc9c06eeba1f421f658f0791f3e6d0a5146392cdf4e4bef4ddac8d4e3aac05de80f91db1c27aecb149b0c9b4dc1939e8014ddccabc7706f5a30c166b8e9eaa9bc2c6916fe6990fd772abf2696f298378e7c18db765c6cd85a67bcce5989b}
\pessHexLine{2ec01811dceed2cb5302b4b69e210c8dd3557517ab39090a0109ecb6f069d9f08518052d21dec5c42f7484921536bea0d8e488738f1ec2db2a52212fc7a08a9f348bf0d55c320db0e9f720567c31d910c574b61e0abb84913d90a52b574e86a94d3e53a58fba728b7d1f9ce8767d1f6b24efc3a5b29bbeed5100f9eea30e66039267ebd9df5575186ab73a937570c58654e60ca6aed7764f28b111199e53b13e}
\pessHexLine{12577ffea73da4bce97413c7f22126397733ecd3b40af499217a1bbce3e0c12f346dfbc796741849a282a7eef1a2a3fbb46b47a57254a72c5dd3359a76f216995d70203cb65b58108be82a998938bc712c2f86b693ffd7a5805bc067c292ec1870bf33eb02200e99c3fc00772afc38266481d2075a0963bc12773965b92c60a0cc73800a61c3844f016c14386bdad9f5dad03471dae22071c2909d61e284290c}
\pessHexLine{c71e2692cac42c9e0ba8ac0855618879d5ecf42889e9e93822e1737076f8ddd0613f65ef0f0ef4d02272556ccd22022d0333c89a0e4e24815ad96cb7d31e4a6fe59e5cacf67d9338111fdcf1ac770a92ec1c9dfbf805cfb696d97193c610b7d5cc2e84b0d382ef30911dd647337c4b60688f07e836a41354bcfe47c3e320bdebfad0b65284804fc80c2dbbd5541493ef64943d45d0b745929133c9df413eb0cc}
\pessHexLine{f04cdb1cd993fae31c584bda2a59eeb0558621c0acb41e918bbe4f7064ff74c5b9d357406a908bf63ee011f736d1d438656504b1a1b2a79b985c2d5d1e3e5759f6ce53d0e70f2bb1f6dc063ebb979697a37795dbe51e77be7f70e15e54e075c08745ef005d4bb25f85f2d022c4a0d245df6ef39d317cb2e2714baa9fab320e77e61f6204e694de35f5c2eb755aeee224c4990e3a84699b8cd83d311a86e0c4a3}
\pessHexLine{95f17f0a12b4b723f0364f44352f07c1ad147cedcb460f5cc640e1cae8b02bb3f242290daecb39fbcbf6e95d303dd8cf5c54eeeeb0012bb87808ad27fa3ec9e891cbf5622426bb7a312acc5b9eaea0aa38e72b4b7d0186a7bbe6168cd1a170c00459ab3b6e70aec0965ef70f8afe03504b030414000000080000002100dfa227e4c7060000d110000027000000486973746f726963616c2f496e746567657248}
\pessHexLine{6561646c696e655265636f766572792e6c65616eb5574d6f23c711bdf357940f06666cee38d29181bcb0b312d6f0d7221262c0023168717a38ed9d2f7537a599b503e4b03036b72080e1a32f066c1fd717df93bb7e047f895f55cf9012b5ab55128400399ceeeaeaaa5755afab4dd536d6d363e37c63cd4295c971a5caf2736b96a656e5c484f9639f258f9457c989d5fa53d5269fe8aa526e3279efc15bf441}
\pessHexLine{5992a9bd5e6a4ba5c9bda326274595566e657546563b93ad3415ea42932f34395569ca593f3dd57d428f75bd90994963330cdb9edc42d524dfa66a95d584dd9e3af20d19e8cf8d759ea7339329afa774697cd1ac30d4d4cedbd5c29b7a496ae2340632725ad945411eb627f411d6abda5dc258b5c48823dda9852f7b5122f6e90e70b0068bf5171ae694ea32a107ef4d6a58ee5a056b9f1c1e1f271f05af1f6b}
\pessHexLine{9595a6d67f1ec42793a6d5353d31178dff60b1d0ced113d56afba1b1bec8544f7f6a2c547bd3d4c3f423236ff0fc0b4020b83ea023f1921da7cce4b9b6baf694dba61a40bc00b63c3ba5561906dad45b78a1863d7413e09c7d617c8d6d9e402ca113882c9a154cb7b428945d0282a60e080f701bd7d40483a1d1b53014bab1b7ed05834ce763544e9a60e3d7572f6946277dabff4aa78ff40251392bf5e1395d}
\pessHexLine{bd9c53d461eeea654cb309e1f309b0c52badbffd277ddeb2d714e1f5dfdf8b0c1eebe7df41f01b3a9dd3c1fb14d5b06d4a7f8865aca7d98c7a8709d165728c1c50c76ed73242546acf19e76976b06b6687a58354c422c9de5444937d7a97f66299d2a5d314b9061046fd94ba78ca33e2b4e4e49daecefe37ef3af6ae63ef6e5bde21295a6b2e90eeec6d6375350aa51ca37bc62082fa8d956348a257ec16277b}
\pessHexLine{8cac4b387f8e01c7438af255cd78bf2fb81f04d4893d08a88da075714ceb173fdda17a9fd67fff919597ba5ea2e810aab31ef2d86a2585c02870390a2cb5297953072ea2d39bfae622c0550fc39017a61853e3ac4f17ca71759fc361582ba3fffaed956aa682c8d6d529564da18c1304bffbf3ff74f1fc76b0783e85a54b2ba1bafa7513ad9d9844392d255ad793e8ead7909e9114f70cf8fe0d58ae5fbc0052}
\pessHexLine{53caf1ff00ab3a44f466ccf2dd202eef07b6cdcb2db41cb46bd00a084d0dc63cbde939bb076bc4c48ea2b35e44e3805e707d4ffe239174e7290d15c7f4cbea87fc2a24c544494f91ec50e94a74a74d9ee23fa5108a519523b62c9ce22849df5ca211c4b6e8ae9fffb85b1377c0cc6ffde68d1531ecfcec37a524168ce5b3c3bd6189e3e2b826f8ba6208e9fbda42e0f5d39d0de63b311b0226076fd9344f572d}
\pessHexLine{ea73648282ff0deecc66b0647061a0c716cc08d257de5ce8130650ac8f82687c2a5ecf1fc24929fb6e63367fec259daebffdc7ad4c90e832e7de523e951663ec2e96da1f96ba7a98e2fcd1d6cf07b5ac63eb1017f6c1f5b21a6c1b197ec356d1bdbd899333a8dba2c02a9e6d08efd9eb08ef591cdfdef58d1c797345c87a00c5d80db1e2d1f91fb916e3b1844277d3d8eb84a4e874270fa67256ed12d3509ed1}
\pessHexLine{8d6363e0fa39ad1c773cfa3c717d558dea436dbe6ac57ee22ddaa86d6c43cf3274369437683eec998110da27cf883333186ef4b4b4540a9d4fcb9d85ca32cb3d10464d6e90f2dc0862db95dab6956e55d19986528de4f12b5bc3d6841eadda123dabd7d2716e5a1f6964b8674423db5cea4cba96912ac6ae340d9dead72d555ce7cfbf03577ca6bfd4b6a10a2c7184c1235519901c24502d97d8634313101f78}
\pessHexLine{82bbd0165d6f653c9d930daac64ae25684b9e560dbaa3a3aa2a02aac8c8219bc5494c4f76011c9984e587ae8accf79ac2c3f461607e57c0407a2d9d117c82692bddedd8bdf89fc3b3023de54ef7f69b214646e3a84535a8d4f1102b6956986df3bb08c30cc5d26c3d5c8ce9892df8ecee5798d549a33afd0dfae7ff8197954e06ba6944ee92bf92df4fa875f5838da589da263de313cc51e00b4e876143e151d}
\pessHexLine{a8b241c9e6c8a94045a0dac26d4947e8197ca2b2d4a187ce365b840d0c7d0563b83af643c516aa5e021978fa1755c2edc15798d121166fd3e8e8c1701872f51781efda952bb887f1db43f714178e04f592eaaac9e623ee529530ebe62978ef2c996c58a803361b2a8a4238792c1e6b3d0cb1442c34c1a1b71af9a92530b0833b26798efcf03005aa131a890a07a7a4cfc837db78c995e48da92624c33798cded}
\pessHexLine{1248ac4a6571451aaf50588a1b69e00961133219b89f6fb7e15a84557c639a041358a0d697948d6c82a8e90592023c55d325f3b7504bc117e1ed05137d13ee89b00e97cbb2bfc1315cb09cfd69a0cfff2bc78c7bbd0939b9f1843440b68d674f24c6d3519c54e3a2431969702a268d3d94db10e7463a36135b3e89ee4f1150b6b7ad664ef2d16e9c473b947c53d5c66d3ea426138d92bbf3eafd3b504b030414}
\pessHexLine{000000080000002100e592ac51660a0000b21f000026000000486973746f726963616c2f496e7465676572486561646c696e6553616d706c65722e6c65616edd595b6fdcc6157edf5f317d0a29efd2d6c6305cd94ae07565d890e2ba560301311462969c5d12e26d39a4568ba040d01681dbc7007d0c5214059afe82bef7a7e897f43b73e165bd97d84951a036a45d7266ce9cdb7cdf39a3382df2b262cf6359}
\pessHexLine{e5651cf0c43b4f7992fcba8ce771c693c1e0eee817ec25afe26bc1c44d20a41c499e16499ccd5990cb4ab23863552498a465a350cce220aed8b4e45910b17ca6c6f23284b072357afde4b3419c55622e4a36cdeb2cf4d86f313e8b6f44c8641089b04e040b225ece856410c81edc67bcaa445a60275e31712dca1566f2440c212948ea9034c1b7bc2c4550b1790d1585f4d8d3844b4906b1300eaa38a7fd19cf}
\pessHexLine{42566213f5c2e8cf4b282f0a5ef24a786c747790f154c8820782bd3a393ff75e687d9f0b1ec26a714ed68b7230c80b91a919afca3c9f791d0f7e96c30c5e3e85783deb3735cfaa3afd3c8b6779999ee709acb02f4f94534f6e44502ba59eafa6651cb6cfafe2ebbc7a12d024b3252f44791e93164617f62b9149314120d49727c91c8a54517ac6970cca4df9344ea05d1c3ccdb3aacc11d46b5ec67c0a577f95}
\pessHexLine{b2053b62b77ffccbefd89b97e20b51e66c7149511fe9c8d48841a6c32fcd6ed33a9c8b8ac11415dc07f747264270652a29e62a85ce4d38bdb2ceb45f7344292dea4aed8c4cb1129ff282391c6a3c830929bbfde65bf6057cc8162e735496680d5dfdc18e8e078c398e8ab4dd446793eba51035ab333661c79f6016a3fc3930f96bbc4561f18cc66a679aef37bb1f7fc2c62ee36ce27ab24e0783a28caf911964}
\pessHexLine{6a5e8a14a9e69353fc265bbfd22a4eac1b9d244ee34a90d27ae4f64f7f67e32f5357e9e344530c4cd8eddbb76c93055b061d1200cbd9740531f9b4e250f6f6fb1fe2218bf053ce92dbefff49e36708b4978ad48727bcb460d114f3795124abf5a11203258e6b268ca0661c67772e6806fbd4b7b23139e2488228fea8b78d9d8b81664a4a339ec25baf85cceb32104d367b493e1ffb89f0f319fd2ef2a5050278}
\pessHexLine{def88dd45a221979a56757cb9c265e92dda998f377439267c20f76e4504429be608f3b5198d894728a5ce2fb3d8c4edc1dd151014004f4f20f4a28b5e5772ee58392c2d8e1f821b2f3b50066c8055078b23157e30c67e6559eacb23c8d81678e7a714e18c83a4991e04c86f4f4eef666f49446df57be8d2a1c2c697d926340b93b8451c6566c325de148077128e0c589427b1bfd09c5577a53f512a12c008e0a}
\pessHexLine{daa07cb4f0b0cb44a7a94930a87ea80e0d70a72e79f2a212a55a40ce9d181b3c0aba4e21ecef03289afdada4a214859d9dd609cdd61fb30ae13cd828dd55767a87568666a66d42768918b74252c1e50619a0d8a8da944b34bf46628bac3ab9c62fc99cc5d13165b2e18c97752a4035668d0743835892472748d1ce410ce0ca9da91aaabc245fdfdfec8f83d326bf180b255807a70d58f26697d8e1e9a59a9f25}
\pessHexLine{14723091594301196a970e9553681ab22950b37da587e3ecd0a46581ef4cdea326e141e5a779889494154ceec8f23bba3356d4325293ccb376114de9c404b8049acac4dc4667832ebe057c4087abe2e79158b3909dba6683aebb4e2fa97a89d8ed9fff6646ad6f06030b639651fcd21c1cb907d11eb778d6a3498b698f0da56c65240b671d1ee6ac15a5b1ca0857607c676cf7383066380f0f7f39ee81188e96}
\pessHexLine{5e714412dc0f80346cfbf61f4afeeddbafb773e5500d471365ea6468fd0aa03be9001d95222dff684bb743743431624ebc8bbcbc52d0f553e1ded84232cfa9acdc24540dec75cbbd8e3065fb9039275e2df91c99ec7aaab0422042797caf497d097f9cd1d3060ffe445ea0b517b4f647e4c06983ca391a802e017728f7cc6624d5771f5eb9ad0105e5f045070adaea09e76432841913533c35857b8a70544d01}
\pessHexLine{dbf39c8faa672a4a03021d28d01cd6b22509b4950907d1e9591372e35a05698f6734755b09111de18e47bbe543cfd3f092d33db3ae2e90e95f338de04d4f7f1732617e6fdb8ff6402214db86795dc4bbb87cd442eea34d60889d00878f5a240419e499ac4ab4673955a7fffe97d1298169672814b279151df7d148918092fde66cd80b94e6a0865e88148e9973a65a04c7f6083f639eb9aa61e8510e339ab5f8}
\pessHexLine{8a2a7bc81aef5157e66391adbdc12d29cd795667aa43f5a85ff2d1295d36262840ee18a16aaf8b766f2508df55c4f14a1db78e03fc9ecba264c82e86ec74c83249b1160b0af9a5f67d4ccda2aacd2c2c7653bbad03b7b8675369680ff7fb1788fb4f8d4a6b3ad53b80df5f36a0eeabff51c31bce2ebef00d39c0cd04d4383c59dec478d74a5f5f2434ebc97b280dc78c687e06ef374e326d56d379633d5d9ce8}
\pessHexLine{6b98d19558d93b952ac2e191355aba1815c2354fe2902de32a53f71e8c2732479cf0652017352fc5a8ccf36a1467239419f8416d11e549c844762d92bc10aa8d8f5162a2ce8c4bc116bac264052f2bd5b537d50999e71b1d9c25fa7c02284a3783e321bb6a319dc048d7194b690eaeed7fdb660c52eedc410d65272065489323363eb8d289be36c1542ba409d5322a5ff4fd097360581cd6e2421048b515b391}
\pessHexLine{e09a9a07c474d5b471c45faa9f30ef9b979c5eee16a855192b7ebbfbb1922eeb40abd2bb41a3eb0fa6ddb5804be099495b1338c4e2159f0f7fc4226f2974492ad106d322b2e9af54137cf36d5313fc01818bcb215b9326649d541d81580d2c5082683ee9a333e9153de979d6a35470d2a48ed6bd7ab1474ce4c73be4956e8978f8e0e38704b2c65d5f5ebd774db89e086dd7ab2029e14b7ad1375a27acbd90ec}
\pessHexLine{39d3691201d9a8e6f5ee4220ce3b1c92546f3c649ffa9deb0f037ecea65a7d5f0662af76632262940331bc10572bb7b956f0d0d09abed6b6209dce9ace07b0fe70db1d09f12a546cae7c086d2a1c59d9bcd948ecaa9bf537e8b4638d566ed322db58bd53a558ebd778531fcd83363b5a0ad5fb3bbd3a269ecd5c6facc9bd572e28d26a5569deacf57dd671640ef8356563763564e46f437dfdd6f58d5cd82ac7}
\pessHexLine{695474695edbc111667f2ed585145b025ed5dd03fa5c3c880ce8ca62c900bb259a48826f7d614ef7e05908029b824aaf3cf6a292830ef755b454d53ad2dc7ac33419d3d5a9be871fe2fc2a41fa4a9ce8425fd40eec452d760a1364a6ba9ea7ed4746ad19327eca832be28d28af09f0a48033c306fe538181b04700c8a54284ff5d06d0134482234c861ead1f7c932a6087b73f9848fd2c2ca04aa7b5bdd62922}
\pessHexLine{55d5cdff0f51dcacde87266e567b49e266f5bfa488d4ed5f856e09e98f8f9ae9568bf54a83dbeb930e4e196e28435d0557ab4278ea51c5ada98d87ea03d5f171bb5e55e283fe85943ee09a061a4070f4fecf4037b128bd697e738e83bab9f8d659572e397b436ae87e0befa62b424261d008ab527ba274c9df7669030b95487b6a0b1445a85597adb21fc0bbaaa427b7ea0dd6385753ae65dcfd9ccb0da9a6ef}
\pessHexLine{10aa29b03557ee65cb4d7c69034237cc474d62a65d0821b5d6f9faf6f75f2b5db2bc4cfdac8666ca6bdb1b7b309fa3b24121e7d13e4adc4b8a5b18ce129c4a053c6cb9156dbaa89e3b8764d03e4ab4415b2f1a9afbf96e7836d53f48c0b5bb09b282872109a20f5d73e8dc1ddb251f54a3f46e60f7a47e5b86a9bf3f75fa93d4bdecb49ebd0e49e73d3122f29e92d42e775b7e23c0a5bf05770e973b18a028d8}
\pessHexLine{f987e7ff00504b030414000000080000002100a5a4d594d20600001612000020000000486973746f726963616c2f496e7465676572496e707574576f726b2e6c65616e9d58cd92db4410beeb299a13d25a3b8917b86cd8a4c85f4111602b1b8a436a5735b6c6f61069461949eb989f4b8aa2e04af177e3922ae009c239bc899f84ee1e4996bc0ebb704864cdf4f4747fdd5f776b755e5857c1fbbaacacd35399}
\pessHexLine{890f4ca5e6ca9de432cb1ed626d05ee2f8dec98938c15f776c590d16ef64b22ce9e81debd41d6bcacad5d34a5b1304d7f6df80470b05a87aae8dccf6b529ea0a52bc4d9aa9824a95154893428542997473b53f71b8b380229306a6ad32eb44f048ab12b461d1a9add1ca144a32622a9d5bd1b276dd452898eaa92a05ec5f0b8ccc555948bc8fed6d1cfc804cf9ccba27812d9481d66dbeaf76aa5d38562eaf2b}
\pessHexLine{49feb44bef2b9966daa80bb21d66acb1878b75295a85de6e16dbc3327bcfe96a91ab4a4f8110bc2f739dad3e357a665d1e0485d3e77812e464e2d4397ca856101a3884f5373f457078444ff8fb97f5f35fe03e82633af954cde0090a7fd9087f0da1c45f2c04eb6f7ff00a42ddaea132566e48298aea5847c1409bb3cbf2127587f000430b212b8ad02e36eff0280068534750cc3e438fe905c2596d207c06ab}
\pessHexLine{f6f6088e6ee26d539d2a5c5f7fff6215a195a455d8d97d94259f64d4330d038fa8e56c5ea29e5e66219a0210b22f32126338826de5b0feee5778541799625b518c2099acf0a45bc2633a1a0fbc496c5d612e9da2c0429e2b2830651845d69c2b4c6b924f787d872f574321121552a384301cd8c6aa92a9cd0baf3f8944b9ca73b4451645b66263847a9ad8595248ed96ba546fa2ff6cdfab97a8fad54b4413e0}
\pessHexLine{d54b50cfe4b4f270b4a24967fd9b9040e2e5bce28facb19535de10953eb897b053097c75b33bce606b53390b1a3e8705bf334699620bbc2b73278bc5bda7b53e5f3f7f4e3ee58deee604c1be43326143e2d7ee9c82acf02256e17dc397a0ec587bc286f7e8b45c2847e20a2da66a7308ef392791709e640d5150608965c31f0a02a246e1542151e365ec686e349e1299aa8003e1b31157d6bffd113a3116b92c}
\pessHexLine{8072a2a03c080b318ea110079402962d8ac1890318c1db7b66fddb9f41d072a0b123691db812175ae311f7f6dc9177bc4953b244b3251206c9073a8ab7deb76fd9c0d691c8a78fbfa0b2946e89369f8bbcc0bd121b0b5883fb8f1bb3e286d731e76523dfc2305042c67a29848fdf88916e965dc487e3f75fc1e143481878672f3422b3f383d138da33230cc2966f1fcb4ac8344d3295d0037bd2a26a9c938d77}
\pessHexLine{5c45d8d84c9979b5f0f6425d6a331fd64a36369960c74bbd49ffbf647215c7e6d577bd9213e262979adb3da12be05eb24d91c75a9ccbecf416a7eab1b3a998955524e6aaba0bd783a0e956be343cdcba7217da47deb01ede9ba86db45cb5bef7ee9598cc4d7b46b4c4525130b08a7a112aee9be821b2ea59051a7fd66666b3b4af88ec6b2bfc82206204e0dd5d0412a5fe4279b583a86ff1336e5840d28304d0}
\pessHexLine{42970faaa6e1781944f65ea6f25b0841d2fc46334e879cf9a4a03985f3bfb4b98aa159a0b0f895d758d068f41cc23d8dc483fbb5e1394e7077f1259566ba7db85debcc0f6d2d8c5c272dce74319074ed1b33a6e5b9e6d929a657e3073e3ef7b44633528cb153e502a11640b318e2ae313a537bae5ca73fdea8e986451c2171445cf1d5edf87423a09189f0638995c411100abb540e074754baa001130fa09634}
\pessHexLine{d5a40ee347839c7480839b5dd24cca132311c5338a47ba4bebfa6d6bb3c1b443a5bd61d651d71d64b3719716372e85d5d232ef98017c8a7a4cd852fa2ee559adce0eb8f884e1c1d9d61c7abb4e317e62c28fdb849f3924c3f0bf17d1d9c1dec1998962e685a73017b211dcc5b86234b88b8cc6d77b84ebb99ef0dd970210f6d16ae62aecb30a657e8466b5a31906c2cc5557b2c21d50f4098c6daf0f4012f575}
\pessHexLine{2743020c4a452f6fbc1bf104a770b74adaef8fd89b40942285f8c4fcde89c2d51bc616104dd02eb68c6864f6c2b708f97134f211d806e842f319e174d5fe632850768e1f4973d71fe0064d4ef677367070e485004fe74f4b35f8acda50aaff09067256212b3dbd3b96b52a3bdee4f2893aa6afb71e5c935d39c3426dc4b7c9f31a8e4c705bcf6081c7c70c41430eae2e1c003a7c4c875ffb592a3a9f366a7d57}
\pessHexLine{4da89362d3c6992182702b7968fe85f5cf7fc122f2913ef657c79e47a363ff18d3aeca10d150ccea2c8b1b9ed146975a2d464959a8e9d5f2aa83759b1b44b5735d6a6436efd3f7cbef979cf159d94bc0f1f5eb98a168e31966e8e07367c0a8d34d67ec74f7eec6ddb4232311b3c8347531eeaa0b04b79be6b1fc32ed3235abfe0de9d3def08ec3f11562daa810c2573cd8398c41385ced9bd0500313e02ab7b5}
\pessHexLine{d211243489ff9bafcdcd5b23c196efed0470c175ccc9188ff2f8d1a786b7a02b9c978c3ad10dc029602ef9ab41612fddfd17917f00504b03041400000008000000210076fe907e2c060000270f000021000000486973746f726963616c2f496e74656765724c6172676544726177732e6c65616ebd576d6fdb3610feee5f71fb26298e1a7b455104cb80346dd1c1dd5024c1562070044aa22ca212a989546caf}
\pessHexLine{2bb015c3d07d1db07fb05f965fb23b526f769262fb3204884df2ee787cf8dcc3b3282b551b3895acd86aa1c36fa4e12b5e7f2fb4880bfe83484dae27c219bd12daa85a24ace8cc5eb37ac5cf1bd9597ccb4c5e88383c2d563cae59f846155ba94a811e2f6ef0df739ee9c9e4d1e117709973306b05355b1fb234adb9d66058c53564aa0656149072a9d1a646670d2ab373379896e129bce35b1d4e2e73a12151}
\pessHexLine{8d34b4a8d61af80dafb7507383ff0d066f243099b6d3e8449331efc28470f8682259c975c5120e6f5e5c5cec1cec3926a727aae212dae90b533789696a0ebb38bd64a528b6701f78dde4733a0e42d58d5f71961642f2674dbae26667976ec9baec4f5ee68855ae8a14ce944cf0a8add90035017c0897cab0020a2e572627f84c0bb80359643b58a96ee84027a4105abec959a33ba0528e4128a88505de4b3886}
\pessHexLine{dbdffefa001ec36f2f850409b7bfff4973be5b82e3930980e7650e1de68725ab20430c1238f91a9700f33380c18e4fe035922b54d94b5c0cd75cac72630d6a5e71238c5052637c340dc09b07a94d81c6be1feaa69c4caa5adc30c381b24c14cf3291088ec4f0249410bb7c7c97d0e3e0e951f0e5fce8e828f0d6744764e15fcf83b849de71738639e244e09507333ff09e3c0e704389dfafe7feb00fc2a96a5e}
\pessHexLine{babda25249d56d85ccedb6f3f212bf96b77ffc5dd080d28871906222f670e3449d33aeeecdda7027106fd123d55867a024827935b29af6894fed799668ba4a945cd577f3cd99cedb74ff63b2e4f95a61997679f6130fa5d8198cf3b1d4442a964d614455a0981871c3a1aa79c612549729b2ae2235c02a574849ac5f60752c4ccd909e9a97a21672051a899c333361506025d7c8f4aae7bff323be4b86b54af2}
\pessHexLine{916014cd6bdc8869bb12a36a0cb4ee7787f7e778eccb6dc5830f7075a6caf2a2dbf17c49177c0ce744ee73c724626f4947477ab4c39886c89776b8a6e1cc526d76f065cba9d8ef8cedbd59facf0e5aab27c11a59d79aa26d6b9a5ba3a76e9ab87a3d6f5716b432e2f4ba67b2be9fc3ce0d0b4bbb5cbd994b2ff7db4da968a575242372f516348ff497a839aaac1ac350e06cb1e15da9a64ef8a03f8e50576f97}
\pessHexLine{147e80f6ed64d291f0ae4fc4f1797000b7fa71d726b43612c641654f3ccbbbabbb5ed3de7879b71a585d464e4b86ad3dd2232b47e3ba58ebd06929329fb0692b04a7517e422d7ee2b8801877d5b2af5bc1ae6a5101593b2039eb6fa0ab28cf6d41f1f016ecc85e40d0fa38af5da118f958e6ccaf63fbb43c13468f70a2bbbfb017bfb3deae9cd1ca837127a4025844392134c323d840df31146ec9a38247955a}
\pessHexLine{43847f5e4c4f492252defba409fa0c085805f1ce8865177d6e00acaa50393cb28b12146239003fc6da0f510fa476229a33b9e27b49dfeb155c1cccecbe91bba2355c51eed87e442847533a037e2eed22df2067a05bc6a3e107783446131ad3474dcf14a2e98d5e016901a03fe44d1efb3ea2d5e376fbf1573aec20c23bb623b38fa4be854adeed9c8572c7dba0105e2924a551f0cc4018b680609c2e489dd822}
\pessHexLine{da7b3d29c2bfe7dbe862c6ba3e8aeac06ac5bd436d0f264a651f399bf61c49e1b79947fc47cb1ad2da7b9e59bcc2c86a36bc3f6d151a1b8fa2afd453cc3ec3c1e9d082788bb6a26d8a9ef3c6994fbfc0e6f6d3a7424f21838d4564418283d15c7f623b0a3b5f74c8078b1e0a21536c01f1ecb80a6b61729cfb19a428b0a5b12264c70921be810d765a79d7ebb8bbddd84836998d3d31f9f8838161180a4dd08f}
\pessHexLine{3aa52de45b8aec3cb6bd07beaedba573a3216bafc67651788a881298da1141378cdc79dc04dd896e92c4b2bfa33aca7b098b652b348da6b76faf0cf00c94e5a0e7b62d6c85f4f37da157d5a8cad8621e3b276007b3afe6d7bd6c8e1a4c66afe0e1672080cf289cbdafff4759bb827337e451d99de18f0e91127f253d14349520e5fa3eb83decfe2be1dded81fdf1bb71dfbaef083caa545783c3cbd6e9b1a389}
\pessHexLine{bbd0b6258f74c513043a813cf1433a633fcf6414d3f1187437668d26bd440f15491b2cdcf1075d6eadee15cc45bf4fab6bcc1f1c49951fe80f967bfde5d0342ea6e376d836c1a3a678dc873a74301d957592c392a8ce0a141d8e8779e047e03f504b0304140000000800000021005fb320baf2010000180400001f000000486973746f726963616c2f496e74656765724c6172676552756e2e6c65616e8553cb}
\pessHexLine{6ed34014ddcf575c7663501c6a7651bb20a2a8884a8dc83ed5c473138fb067ac79b48a113b84608bc412894525fe2b5fc29db11d4495b61b7b7ce6beceb9c7aa698df570a19c375695a2cedf698f5bb497c26e71595628438d4c3d14f606b5c30f4133369d3c832b0dbe42a863ee4452b0d025c2dad2abea6f0803b3818fb87320b44ca0b1126d44455d83f01e9bd63b262c42699a367894b0b1a649b14a1300}
\pessHexLine{b7a8b69577399cdfa0dd810b6589ce6d420d32ce331601e508288d4499c364cab468d0b582465a9c2f97ff318d144c8b1a8ed11fc1a5b7a1f4c11e80f7b81b8f0bb44df0c22b73a8718142d64ae33cc82dfabe7cd26bae86c3eb7a4b72faaab914b78c69a37bc2624d3d256ec0060d9f34cc60ffe5e767e0824e6f2957c3feeb8f886504502af0ab3635e60ba12ce88cf0330647b9e4b1e6bde5254c3046021b}
\pessHexLine{8b4d6c7bed4ca0f53cde9c77840d2da91d00af22c253b92cefb704dc9906a1cb60fffd37bca4d15268979fd0779717b0fff6076e441d686d113dfb772e1ea731cc787d8cce704755a0eaee31ebddf214b7962ca7c84b33f0c60b32e68b93d36235124d168f5c79b15aa7fdce9577a06731991e77d9aa784ee1700a87ff800fb68d8ad8e86a919170ab6294841794f82b9bbe22a5ee46538f6a3e25c510fd8018}
\pessHexLine{c3ad8091559a9f31248d8efe0b7f01504b030414000000080000002100da88c9b866050000bc0d000024000000486973746f726963616c2f496e74656765724c617267655363686564756c652e6c65616e95574d6fdc4418befb57bcdcec74ebd2a5e2b034484d48d58aa256047189126bd69e5d0fb5675c8f1d67b742e250a1f68a8438a172a804fc02eef04ff697f0cc78ecfd724250d5d89eccfbf5bccff3}
\pessHexLine{ce44e4852a2b7a2459b6d042874f65c5e7bcfc566831cdf863968b6ce18976d313a12b558a9865ddb6279c259990fc2ba65fea6edb8b93d3d3f05136c7d62acd8f1556b5a88492ffede70b2e35f7bc7b773fa253feaae6b2122ccb165495f89f72bab4692d68ce252f59c51312ad037ac9177a44f05b1442ce89cd2a2c1a93992875e55db24c24a4eaaaa8ab90bec17a624211ebd224a1a9605ac325d3c448d7}
\pessHexLine{d312db91d367d60d8bab9a6508a72b2663eea919966113afcb332ee6e292e345922bec192be7fceb5a8674f79e2759ce75c162de42b4b9e5344e795267f05bf0de78ab09b403d5519dcc79d5ad9e56658d0c4bde2d7cc97b8b17bccceb8ad90e58f716e523e15efa4e3d630d0db6cd1ae9188f848ec4fc7961b057a5f63c369d96fc925e3051929fd384566f7e0e6872488f0114b2f3f1a43ca07f7ed959e92c}
\pessHexLine{4f55768946c1c2979df9eac79fc86f343e9f8128eb35939fffbcb050fb3664a3c38ccb79950681e7257c462567d9b1ca3200874daf9dcbefc967783391a5f5645dfa4bac593732306fa52a908747b40cefd3eadd6f788e69f5f67702776a10c0ae1f6e7c8ddb98c06b2e209fa732e1579b319b8198ba5deb91f04d89a19a3d96d4047d313b9b4c7e26311de6ac207f26e4b192f3d219b74691f5e1cf26874d10}
\pessHexLine{0461a54ef2294f1268c1f3c05f55f27c3bd348173ca6d7f95ebaf910448379222522bf95d66407fb6d03c3d425aab016db1bd1d36d041b03f488f617c79659d3059ca4ec92537a7b386d5c72bd1b88a883beb3fb89eb3e2c5a801146675be6a3d67064d96a0c22fe2ac2e324e3f9795bf02cc3935f6186d0eafd1fb35a127f45879f93850eacf2db1a4c7b2321bfe37185314211760523f2538ad0d09249edc0}
\pessHexLine{0ec7dda7fd955ee479b07affa7e74925cd3c82d83136c890939539f9eda89b38b1059b1c8df176cc6422124cd35608fb329381236051ebb473b705761c365cccd30a1b7d53de12d5b5ec88c384c72ae1bb987716a6d928f216dbc68151f97e8925e2dd54e280f46f2c52bb514cbe3f6b272f0b5ae119306d209348272a848fb4aa65b297440bc05c29a38ed5db1f9001a6da72b446b0d141579faf55ce8d46cc}
\pessHexLine{e4f9d8a6baa313ed5464ddfe8fd1e6a7e6cb3730b933ef9aa0c3fac4a4ebf91f673821cdb98df7e9228a95040f69ca127cb3a20054e9b27fed708c745dd8633f4212dbae03ac2d9d3d0ef2525186bea4f8810535ad18ca8260e2511a8f202270dca4626997f33c425342c8d1ed6fa31a8a6e44dc8b39445a03ac81f5efbf5c16a8a395fbba48b9b40bad88d385eb6b64ffc9e5b0f5ba8254f251aa5dfe0363b8}
\pessHexLine{a7796fdb06720c6c37318a298d039c4a26285c52aa777858c731d7fa1a263618321b4c1cb9a1e88f2fd6e7e8058ebc771fe8d30717e3037f7c20efdcc7d2c1f8421e0cddd4427e65e381d6e0deb03fb8b998dabbca91a834083914e2810de1df1cc35a6e8499acdefc1adcfbc47adba9dc4aeb564a294a950b8b55a52a5cf0d89dfb0f918b832c337733a39e9d2226c6183f3e3874e82125a2bd190267db4a6d}
\pessHexLine{d4559a2b2a686eaaeee4754de29bfaec05b7a901744f247ca440a5aa518e4b8e1fce90ba6a6cdedd3989313aa19ba01dd204cec36356968b63902bb4d09cb8cded31b9de688726ca1afa93c0458876f4664eac2ebbc69461a9392c4ef2a70b7bec325212023fdbbdf48cf8d539d5dadcfa818d6bdced6d8065d04f0f4cabf664c5dcd8985fb6451146ce1477d59b8e858d0f8a03578f1b55086c5c50db47cbce}
\pessHexLine{b2a133188cdcd0b261cefbab42e3791cc7caf57f2bfc0b504b030414000000080000002100b84ba3106f0700008914000020000000486973746f726963616c2f496e74656765724c6f774d656d6f72792e6c65616ecd58cd6ee43612bef753d49ea29f8ee26e8c03c399396466364880f6c4700f60208647608b744b58899429ca3ded20400e8bc5e41a20e75c72d87d2d3f49aa484addeab61dcfe4b2f0c156}
\pessHexLine{b15864557df555d145552b6de0dba2314a17192b93efa4114ba15f0bd988135129bd1e150f299d08d6b45af0a7eacdb35cf0b614a3d1179fff03be864c5575298c80ca2b002f325328c9f41a4ab656ad012d1aa16f4403ac2c81718edf0d9816f735e351c6242f38430b355b978af1660cb51635235bb52e2a32a4d50ac50b6572787d0a862d682b3485b811b068afae846e4668074c2ee0aa788f3b4bb61025}
\pessHexLine{dc880cfd40c5aa2d0d9342b54db94ee0f32f469255a2a95926e0f49ff379e7e569cefa90a95a48f0f2b3569e8946b53a432ff622c2e4aeec65cb97c274d26f05e3652185930e0c774b6f730c4aae4a0eaf94d6c246f0eb2ca3409d1637caf8bfe715867093022eaea054ab990df337ccfafae3191cc3db752da29fe0e295aaaab9a80a5dc8259c5d422071f12c84e31723004c1bccf04fa8d8fb195e497ad98a}
\pessHexLine{64ab595115b8ee658664cf0e0e0ea295979c90e4285a45d3774793832898c593f0ddd42fbacca042f0cc2fc59383300a06ba617c88ead3c82ac7c133af388bf1af69348be9cbcbdc7718c6b8012030514072d4380ca39398168f42fc655093f61d85d103b04dae5c94646cf0f491549200dc5a44c1209c10ac1a500dc66b86c50077fffe2d84a0c6e05c8346a1fdbe78237e105a41502934de36805beaf0d25e}
\pessHexLine{726fede292d6f0f2acc6d0c03785a4e8504443b8fbcfaf56506fa526b769689252c8a5c9bd909350335ea04192d9d89d2bcd1b08f224cb956ad08f30698a5b0c29affd122f9685b157b0378c77179cab7517602d0c4350f2b7362c3904f79441b2680b84abdf0913bcda0ac8376fa3e38357a22cfb037cf8482d76be5316b06a951615c53e7594912e548be5fca344751beb9fee4d474eab07cfaf43078b2b72}
\pessHexLine{e518ae9f4fdfa1761cab26f4d1435dfc03d776e477bffc21fde6a62e11efc79b88031606e5a817e0be8db969b4b0d5fc92ce94616784ea938eb137d8df87a887e7303dfc12ab4652390c8c60493833447de8f6879fdfdf7df8e06e3c7e8f6e42708bf287a07d26324c2a3a8020b2761030dfa1fe3d20bd4d26f873c34ac21bdcfdfedf37cc24c891a914e9ad555eac415562c9f0cca0d6b427c51fb7afd64861}
\pessHexLine{daacc3c4ab8777bfffefb11311774f3a918bace0e2238fec0bd601a43f083347a2c057cb6a930404d56d32b59a534008583bb0c7a4321ae6872ebe58770c475f68c17f6af7397dac761509d55f1434c96a9235ce0b2fa2fe656d924bbc2365cb24a43a7d84cecf1fa5f3f3219d9fff5d3ab73e59079ec0e7dd6dec751e2475af3527a5614670256778b39cca7e8299b43a842c853029455aab9505d116b8ba3d}
\pessHexLine{b5b229f448c351c3467c83335c1f3d5642f5134a076d205e3f73507db836eaa7d4c4c096f39a4882a3d7b943e646faa243bde3514456984cbe028e73500d4a966bb8e0975fb95bf6d6d00a1021cebc35bd820be25a8fd794d538b7f04b60065d91436bf9783676b0db338ba807f58966d5c366116250a3d969b4697bd6f1e015f6746c60e21467476c5315361684409854bb199e244633d938caddd99589a2a4}
\pessHexLine{9929a09438fb292126e7618fa05561f242faa80dfb81ad4a6a28ee08842226bc9004495d2c730349d29b69daeaa5ed76b6f7e0175a0b4e714c16dc4ef0496dffee5b175c87a4e5c369a375b1af7ed9997f6da3426ed04c4037a0dffda9a1bb61dfe2ed84b969f2ce58ca3128b2c199947cbbde5c859aaaedbad88742cb4259cee452784fec9136f798ddd77ddc687e2242c3154b4e7bc167758ac12a644d9380}
\pessHexLine{9b4f7a73fd85a936b6b0723e761c874859664a2e751fe05277ac40b5850170bfae8c6540bc4ea7581516423ba379428f108c9ac0170b7a9f3b2e76c9ef7368190c53ccb1a36c0f62107caf934296a0afca7010a1943a8f23d47c9750734ba8d11c299522d798de15a6f16634603cbe6f63fb01b2261d072017acde911b34fed850692dfb993d9af72dd16f6f2df0692d5d29fdafd4bdb0f68cd80ddbc9b35b30}
\pessHexLine{731203ce3486d6cbdb7163c6cee971def498e67546d4f7b1d3adbd3baf07d746fac18370524eedeb526e265557dd791d6ed184d3de8192ade83d9778edde013eddcf7cba72d70d7128b4dd30f7dd10bfddf552bb69981443de7ee24c6ec16ac7726bde98fbbc1fd8f6b3b7dc32638d10fdd989c345e613c362ccf8641018f706a213301cc156a1c7c1e498c67cf791d354101c59c56800779a1172372a6cd9da}
\pessHexLine{0a26751c7c5baf60dbe08b09f4cdb5a78c9e08842582ee099366f4862112ef426203d2bd64fadac9b6d8636f3aa789c445d619c1b78b654ea250f7f6708f079afd914ffbab3022cb7bdf52834bb88a7fe2e3d762c0bfd278c7a7c1307fae6720fdd337fd728d6b474a63438ed03d0ad17d0f89545c5b76a67f3a6cba25228c5e467d86e243ea7386d23aef5bd4de71c8dd87db480b7ccb631e4edd9d31ba97d0}
\pessHexLine{36d4b2ef237a7b0e8e89e1867fffaf5ece9b2a8d9f906b77d456245df2bbffa4f03a36e6a3fe1182294093bbe4dbdc8c9168c726c3196c4ce9bb1c8d70547bf01f667f02504b03041400000008000000210000372a3ec40700006414000025000000486973746f726963616c2f496e74656765724d656173757265644275646765742e6c65616ecd585f6fe3c6117fe7a7983e9514199da5d869703d17b09d18}
\pessHexLine{2e90e40ef601017a908915b9128923b9147729ca451ef21014d7be2540bf40d14fe64fd2995992a229f9dcbef57288c8ddf9b733bff9edf0d2bc5495819b541b55a591c8a67f2e8c5ccbea7b29745dc9f82e1285933e2775978b2cbb955ad55524b5e3bcfae27770a5eac26858a90a04442a2f3369244499d09a54a19291dacaea018431322f0d889591285b805a6a596d65ece42aae33518116a43d85f78904}
\pessHexLine{74a41a514412d222caea586a582a9380ae57ab7407462c33a9033028aa53b99501693865ba55062ad5e0962862deaea4885f5160a242593c9f06942fa049f07f28f0002b916653f8e29553885cea52a0d377dfdedd8d737359c76b691c55a2de3b727411611634b46237e8274b0bf9ae4a7381e73d92d9b1e86d9b1b6bb3ddbcad8b3ec563051bc278f5bb74650e44df2795d489ca626bfc4a55580993aae256}
\pessHexLine{141f07afed21b88c69b1feb688548cbffdc237e93a45ebdfa42c8d07fb5155b176b434a12a690972b143a795594a8182b3b313fa331490bb521512ad097a9d9a2e32989dcc4f6d783ac29f182ed3f5db5256027187f02aab742b104c582455c91c2b19d7114ab91b780d8fbffcd303b7d1f8f81d02b57dd78450dafdf433348f9f3e21109a371b0f57ac326ca0d1e7a4750ecb0707105db8cc51e262939a04d7}
\pessHexLine{7e8222cde0fc4f50ad327e8d148266073b0d6982ebb8069088ad8484ec589f3b70298e692ef390e4432db3154ca71e4b6bec29f86063087e1028a6e2506e42b50a3303c902bb836c3ffee35f2c2eca327bc0057e913b111958d51822240dc5653d36638f680c9f214429cf7162b9022c425d7296d4285125aab749fcf083fc8bac14b8dc87b5a64c94dee270fdc382d63926d78852a281ebb400f714eb3d693c}
\pessHexLine{78fcdb6fbc5062becf510c990062ca5025e294ed4e3359ac39c7b417899276b969aff0b9df47ada695d14696b65a6a77c7cfee18bbd3d84214c3e3c851d3a52694374227570a33c40cf1231697de281dad9f699428a525c41e8afc557ad3b96f4fe71285bcec89145e10b5a9b7a26c1b109bbf421a60092a499c74ab1a929a619e85fea82f0cdbe6e4d82ca71e697b56bd5396459d53a3487b24cee1655ad8e2}
\pessHexLine{ed15dbfca131346131417c788d8842c2761350b0a4305b28609e67f3893b9f24bef2fcb389cbbf7fc0d72f27ca2749ffecab165ac8676fa91ccf806b03d5ff0bc0a2be3684b218c3ed70d6a1cc30c432e6510adc258ce83af715ff78af365e2749170f091f61ebe9b24e91d5da926345f119e81cad2ed25e8ddd8eca6b819c56bd675bae797dde1db053b55edc9731dfc38bcf6a3461df367d67ca46007eeb1d}
\pessHexLine{81042dc8a982ddea0ce14175dff786df670981d0eb9c4edc6daac933feedebc2f06ad5ec9a7fc48e3f3b415aeac8bc1d07c225de3348e9c590d25fc0939b6059e1e44d498f1b7edc589afd1f91f612caec994be2924b0ef33526f4f1efff86f9e48043dc3106bd561d49df5e483bbe8f7c4c48b0eb02767599a5088901f79d434ed11c2b046085963c025c52098ace4577ebb9f3fba37adefd1cdec0fcecabc9}
\pessHexLine{fcbec032df3f31728f9078cd8608a47ca50d1bc92e2b5a5607cb97ad3436095368bfc130b719edd72e688d28c59f7918c5c9e9d7bc8ffeed1dd932ca1eb95473ae10e6bc254f97b9fc4ac9d50a43f58148b47b5318ce8c008febc48fdd3aafb4fa5c909e00ad8e4f79b55477e6f9a7dee402978ccf819e7893a7e9ea27073ad11dbd3ddd77dad100271eacc80c236721baf37129cc645822e187f89fbb7c8058}
\pessHexLine{46692c3b7239c8fdd1cc1fa677cc832ff15fcf7b599a734dc66cf70c2da278e78d8acd1ef763557772d9ec3762de0197a6971d243b9eaa7075382de1b0238b1833b33234bbec18d5d6927a6a49fd7796aa749d0c4c51bcd7646830b48fa87a44d49f052a477633b802ba897b8a83714a1372d87df38454806bc40c250f87b74debd0363d77add3ce86aac081ef836c02a97818bce93c098130325df927ae9910}
\pessHexLine{db320b5d4c185a37d359279c2082104596a2c6a865af5353e1175048b70bd20cc1d166cb0eaa6c845a8ae5e91e091b557d846270a9e1394adb95e86dcf8d7dcdb0f1481bcf1676434a4af373614793a6d3ed14b8a139e1ee38a16c3db4f759c18d9c24785151efbcada66991d1844ec3d1135bbf2726fcec007864f0e39c0db9c5e6963b1d204a44b196e897a4f0a220b69879cc0ec8a65fcfda85fbf9e40e39}
\pessHexLine{84eac7a658371ed477ef60f1472832420b0635dc0c902416fd71245d0d47ef730ee4b35c3860e5e758d17bfe902fd842453c24091daa8e9c58515a64d1aac1db18c950c47198d75930785e1ce68b8e1e24810ae2c02c3a9716636dadbb4f2695cbb5e8062dd1eca72c79d8e6fb6189d3bc8ee8fb50342d0a46f7c3e0ec13175bae9d3df122e9ecdb1ec10eb2cd052e7fe0d5197597fd616613a26f314d1edb01}
\pessHexLine{0cfdce3a001ef6f9be3cc3bca012028852d9c7b015592d17fdc7a668258d0e98bf0326496b3ccc45f9e4bda2ea2da0d6f4e1efe6edbf588496f8afdbf4d9eb846e0c64b341cf45babbdf0647b6a432b856e9b46d7a0679d88a23ba9cae5314eb3d501774f7b145fefe766e11dc1eda1ee198c1bd0a5dcd4e8fd9e7a66586833f2ad26478a26ea4783a149b27d3f0de29851d3a16ff563ab4320b67cc2fc3b6f6}
\pessHexLine{5f68447fd46dbe736cc619a8f9e359c71fe412950f58499a601d05910eb62288ccc271f08afddcbf8ffd07504b0304140000000800000021005d84399a281000001834000023000000486973746f726963616c2f496e74656765724d65617375726564466169722e6c65616ebd5bdd6edc4696beefa7a8bd2325baad1faf2f146b16511c23013c8956cac29e316482ddac6e724db228feb4d4c906182c064176}
\pessHexLine{ae0603cce5602e662e6680b95c60eff30079083dc97ee7541559ec6e492ddbbbb165759355a7eafc7fe75425cd4b5535e28bb46e54954ea36cfc65d1c8b9ac5e4469759236f528bd6dc4791e65d999ac555b4de51de3cedaa21bf57595ced322ca46a3c78ffe49d01a8f266923ea282fb3b4980b35134d224559a5b91451110bb990d552a82ac62c7cc8a289cc842a7854a6ae46b98adb2caac4a48a8a693216}
\pessHexLine{dfe0f9348bea9a76003a6a5e45b9a8daa2165355c469932a2c6f29e432aadb4ac6a34ad669dc4abbbebc0617b49f226ad285d4fb93d5587cd9d4a2c1de54db10f1b8054f6216a519a88cc5a3c7a322ca655d4653294e3f3f3fb722f8a55987181ea95216e2b92c6a79929a0f9f6673c8ac49f297d1d5ca9333f9ef724abb16a7959a449334a3ad4d3f534553a94cfc6b1b154d9bff5b91ce54959fab0cf2d22b}
\pessHexLine{9c46a58406ab2689a3a5fe769e121be79a19719a2e54f3e9141cd4bc59d057b3f1f3945723619f9216be88ea44fc524bf984858c3dea151c4b393582368fbe90510c7dca93369ecb468faea7f8158b9374fe35b612c148ead1a850c554e565db44930c62d69ceaf19f592d8e46d16452c985567e2dbcab5a1c89971083b8f9ed1f7de1c5f8ca9f8e8ec593bdbdbd1db6ccf36922b16b39be1298105b22b12c9b}
\pessHexLine{e46e1adedeae598a26fabbfba358ce047672dfe2fb4f7734795e9067c148487f3c4fad4cbd14dde4375fc95fcb4a89cb0be1257838e440fbd492c8620e2d3512c28b660d54caca149a7a2cbc4dacfbab8f4ff5631011abafcaca4c49c607f8d9f7c77954c24faab93c25e365a6583a56e56b12b98d2d7a1adffcd75fafea71268b799360acc2b3af4b366fefd7b03271e9833dde5847ff6e5978bdc48d6074f0}
\pessHexLine{d8ccb2f05ea4f0ae660cc39379d92cc3a992618dc035ce4be1c1aba6956c245b7edd0d12de5751339e264ad5322c21e824f67d23be595b88521cff422ca066558972bc407cd92c55f3b2c4779878d52cfd3151f35c6b63aa86ee82e88eb12171f3e7bfa900ff94c1e2e6cf7fc75f2c3f02a38ba89114b154257391a7d7320e11d30af1dd6b08f69b6529bf176fc071834fe23594f02b3c7e2d6e7ef803bf8482}
\pessHexLine{6e7efc8db80eec10bcbff62f3463256915e1e8358496e3b3777df4dac74c7ac6e3f07c46cf7ffe0b28d003a67bf3db3f590d7abca16faa143cff0a42cafdb1bc2ec91b66e21852b05fc0e935718a65ae7df7e9929ece88f9eb6009a6c9c7264bd0ae11c810c3b3a57883ed982941bf9c65685cb77958a7f33c0a8cdef3360bf130a0df882f6a7a311a59f9b1e1845a195a8c1f60db5a021bed9bc5769755af0a}
\pessHexLine{32830584c4fc03ec53af9fc632ca5863039f35cb60dbca7795d2195f5ad50d2fc2736f71a55b22c7c09c2d7543d91876af58c58af53bcdbe27ab71671143eb70b90eb47e8db10c580c7ad721eb07529857621f9fb059798d54dfef4c18b56b57c646c1c4d6de5ec8f05b4c06c720585d89373a68983d5d0cf76e751794800edd100ec006966c4e2a279b2cb4e4717bcf4e7ce3d6de7ad8e5acf2159366863ebf}
\pessHexLine{96d396068d35fed1ba2319c09968f1dd5d55fbc6e049a307c6ea0c9a7a25d37902c0e45d1e1d5ffadd041f3b2c69224014323f41c1478cdb0c570694e5b2208c25a73206c66a06b86e6681a3c60d3087143086011889276a1a32965b93eec9d6f9c9151bf33610ddabb429083d759c19214ed222e6818623bd8d4bc3378736057931c15568352edb3ae928629247cc32358d405c27dbe8cf6e068126daac21dd}
\pessHexLine{e84f63da1ad832a8c46e2c76d30949f00a1931f9c8a085f7758e18fce5740a8c75c4016e5f4b0c4e94ce84b7260c109bbe1b48636deb22419049eb739573262c4012d1478abd80179c2c458ddaa211cf3ef985288091c3a2cdc901bbb06fac25cc9456e5c73699f78ede34b1a4894e1eed5c70c57d49c52f28a43dafee88d883c86ced64b3919a85284e7f483208f5322560244977380ae1318d1d231410a5a8}
\pessHexLine{5b5d9278d68b7b4d9f9085d3ee76f71ffff3fec187260d9a764ad336b164deeb00833143299c6e97fd0c9182086c12b3791fcb298d58336df37a462fb547aebe9aaa946209edef615102f39308db992b98cf16deeb2dd686ac680f7e680c5e6ce5c8c4b4e3ba569742a84913812b427dcb20a19f85c17e0b7e2faf232aa8986268668fc73eea154c090372784aa26fb04060444a642e82ae8a09f5d699ae15c4}
\pessHexLine{248aef2c47c014dbc21a3e45dcba5b2e1dcad1e1c9dbd7914f0729b6f91e1c697d7690cc43d15c49315b3578b3e7694e20fdff615f83157a04e7b9108ee8fbce0e8588ca1238c69d1be6aa50e66d4a0d0c61c74e5089453512fdfd76d62d69a6fef43f5a1aefa46471bc5712e9f9702d92bd23347647ff69cb5a04b380fd31a0352ffa7d38e86d11a48d0c6711a479f189b5d981bc2c2c1ceff71ae51c8485d7}
\pessHexLine{5b2b639d9eb6f36e3163928430d78a9a0b243c5ea75ff5e7ff26b9f585341bc263eff060c7596f57db870ed2abe66895edc5e922cc6498ce6637fff91be1c11911e65244be14f8d747915d8d1c496a51f11a0187e8a8868db459ff45cdf0d14a38a32660da24fc759a44c55c423bb49f7b1cc79de06d6dccfea35bc9f2a2e14092cee648ee268dd972c324b380f09703f7ed9e9c0c1f225df4c997374b82a3f4}
\pessHexLine{a9790d77c3f51298de07f40138afa9d26923e395a2863675f3c3ef45617d11550e208ec702f283c1ab288e698ad669b1e2bcda7155f7dea3d00919357038f07b3928a09c6d6e44bac15aff931a4e8e84f41a4cf0d36abeaae8be442325e8080273d56af80f410080c1ef2ce3ef35f975629f7408109029ec60c7070240d33ce941a0975ce2e3e5b383b72b1593199a51d299707bfbf36bbd857bea27ac776226}
\pessHexLine{2729269fe0c1c1ce8348d8f6c43b5a3bcaa011981f2c873dfd98c44675a249098f9fec6d8dcc0698ec8c818b158d01608c5d38ec2415cb8847ad01b46d605d5259528cce68684da9234409934ed3262c113f9d5d86b4cf4bda27dc564076e09f57120f84b56eeb2f813d52f8586d1ee630ac335152cca331fe785f7bc85a97712a533efb482aa316c865754cddce88232a8913da0335b6c675faadec805c42dc}
\pessHexLine{0f4a9975ed0c1a2514bc122db80e03a926e9b0aed92d395217da74755de50faa0c3715499d373da0aa06a0e9dc4a431608a85af2dcbb2cf2e9138d69e89886ce2e740b5b5d7d301313d516f1fb31b2d9e7982ba6d305c4cf54ae132875618c19c2d6e62d085bb314bc11dda9f7483b0e26d7751ef3bf167f4906ee504da70f8b787f6f587c48501cc8ebbeb0c88efc1e9151cbc276a00f74003b1cc6afcd8cf7}
\pessHexLine{b1ab2d662a8bf97c51e8ee017e739641c0307d1b7618a9b745808d9a75e6646dac1f5320037e09cb742e5591a84cda424273f342b5558ad113757ddee65b34d7b68cea24bc041c5e8a67c2f6c1a75185f2869afdb7ac10f043ac61caa748b43507a54b7fa5283b09929300ac05990a92d45466037b0c93a806baa82a020d35d09db150ac6d04c6ca1df5b0117374b4098577a7e95b7b04aac927b2c278cc2093}
\pessHexLine{a4701b127280c029f22627461a047be013414c705c5e029cce1a8a0b81a1649159c84705c007014795d01cea5ef4ca4e3836ba58613dda507ab1a9c599397383b35de8cea8e52256bb1c00a1c69cc9aca71d71e7009e9a51e6bc62fe187adf457d7cc5161422e81472ce3069683b5b4cd6e08a8b8147fb04116039365150d0edb7d8329478d4a309ff2d62b22e230eb5d3759db9019486e64c166a2fac07c213}
\pessHexLine{7431b5299c6dd08cf56ed28c8e29c3009716babefcf8016e894f6b2940a3e523f1d33f4e01b265ccf077acccb5887395b53a7738c52a35f4965d1fe2b6e065b5e2b1692dfde3bdbbc319aa55ed7bf7f95bc9d73a42a7527af0ceff25c444f03deaeb7e60a212b57eb2588b2e61006c6ec28aebd98ca34a1e6e18825bf357cb92b190646263b40d2fdaa34b444f592d64fdd1988215772c58c6be15c9b7eb25ae}
\pessHexLine{5bfec1562f06db334793141710a0e88068405189d07ca758b6b18aeaac38347f68177cc649d42e7ad974b510d47f871b59721bdc8815e9f8d0344bcb1265e6c7040aefb605093283a2b841bb963129bc1cecbc13373ffecdb6981e8224f4fcb71e48f80f4513dec1db7c430ed7b47a9461529f13b542e74f427574d7150389db79d4ea24e3c0b25d8ec398b5e4658009a78a126ad7c6fd9e70c4268cad4089ee}
\pessHexLine{57120a397a0f50722cd62cc0e40df23193e723ea245531f7b792644d28950e8f988300398ffcae2b678d885a27747faa139f3e99fc9c6fa0c13dde0d6fa7954a65fa8a5a344d84bd40a62fa8cd5208025b4f760f61768d3e99ecb20e0d0979c8ffd5dd194bdc0cde3dbcb359b85dc97edf69495fd29f7165cad6d96fc11cf4e913661e4066c803ddd3194282578a904c3f97af11d8ee92e8a6979ccf78d9328f}
\pessHexLine{aef58d152dc6b4c04e91636e7efc519c5227a3a416c95b4722fb7eb79f5b0bf77da8f0d4a9db69650769f50615cb691a4b9f2af8d1d0d44fb5919b60e22ecf021974f3d3624a05cfa9b8f9dd0f362754ba3db83677d86837ad74912cad4ddbdb2e489d4c821aaf9a81ace1704338992a49961ccd347eea627f438438209e9913daa4e511595492bed7397b367c76e8aff22a29ae733cfda3bf32f27895dece13}
\pessHexLine{0b7191a2c581186af1a043f9f2d2897747626f751756684e475a830f0a075d3c26d709d9c3dd2ce9d8ac162509c3d864d66849f87a82c1374e75c324f54d8f913928b8856ad668bdf0bf8dd1ceda35122788f996a05e35fc44341538d3176cf5ad0a24f7397519e0b4ea4a02c2274b7d8942df9f28255d868d8a657719d6c6b2806fbad6347104a453c952368c0e6b8ab0fa622ed77d63f1a940d50040554993}
\pessHexLine{532a0a8a985b283e98d4e1330674ea2f69502357df0ffdb03038ecc26cd95fd9dc40d134779e3ed9b1d704db225d009895e6cec6a663f70e5d349f51ff65fb4b1afaa06d78ef8284f222e28b84df9d992b7c3bdf8b37c0e6f9b9ccd38afcf20ca220387066f8a5c8fc926cfb60a7d83d340faef8422add86f5f6770f77bc97e4492fed89f4737ebbcbb765298ae2f581cf8c3fdff1f0effed39de7bb4f7d9a76}
\pessHexLine{4829bcd3d8a9ca9685cae9a002a1aaff02e9134967fffdcbf16b072e62007546ba89cc89d6fa2dc8f1dd83b0e346a4c40df282d320a5630c705aa8fd4b9d3c1dc3bcda0ed3717c1f4a672cc9698b416e5dd3d1abad75f4aa4bb09abf8e6baccc64756c9714224d620a214c2b1a9bc1bae68e3938a2f24a0f0911aa6401f0a4433f1e76a9ec8af1f5a68bc5cc3733b1d6d38e4a1411f85bb64dc822777bd6fd76}
\pessHexLine{58e04e4ffacd2bc0b2399ff674ebc77cacdb9f4ef2aacf4d2c77e7f290401f7506cf41c846769391894c65afd3af392b51ed2d7f3561117e1683d350bf4739ee637b98e1c67593770db0096b99cdd618d787a0eef618c8ee0c52146f85c2d1917840847a686c728efe37450347342bf56b199a1ee7b070b5c784294cc1f401b96fe700e1e18554360f9eaa4dc172ce3e75b4d9d38eef0961ceaef521fe904ad0}
\pessHexLine{47aee065f00ae6638e4c89fa45df44e983c3a65e0a299aaa6e38227e8147c8c411c1f0b5f6d3d14aa760909802d743f3a81c7c6760c727e5999a1f58ebba1818cc006a502f80405f381ac1d5e9e7f6ff49e57f01504b030414000000080000002100edd4d66a4a170000c15400002c000000486973746f726963616c2f496e74656765724d6561737572656446616972457865637574696f6e2e6c65616ed55c}
\pessHexLine{5b8fdb48767ed7afa8bc9112ad69c9174cdaee046eb70defc23b762c0fc65843e69254a9c9698a549394e4ee5903fb1004de7d0c10e42958200890e417ecfbe69ff897e49c5357ded42d8f07486600b74416eb9c3a97afcea5a864b5ce8b8a3d4fca2a2f922848c7bfca2a7ece8bdff0a0dc147cf12c488a5fe749560d92bea138e4e9071e6de07aff287bc2374974c1abb27ff02c86eb3fe4c545ff907fd804}
\pessHexLine{59b559bdde6483c13777fe86bdcc38fb1119655950255bfe4d5e2c922c28ae1827de923c63f99255316769be63611164513c664f82f59a2f187cbb6055b0e6e52028388be2a03887cb7ccbe1a98c55c98ae79b6accdec0e341546d8254926165b05aa7bc60e566bd4e135e12858297c962c3bd41902d9866a4e051bee5f02129e17310c54001260fe0d928e265b9dca46c09e2b99306214f71924d0a34ef7c33}
\pessHexLine{c882152fd741c4d9aba7b35997489faa450ef235f0fcfc2a2c9285bec83a54655f7b55e4e745b062bdcaa7493bee36afd1e8e6c519ae74937275fd390f166992f1d3cde29cd7e756b7dec4b0fa384f17ea06e8f9352ff34d018262673c2bf96992890f8fd373308d2a5ebd08764c9ac5f759b2cc8bd52c4f41e082427dec1bd0358365874198a4605c49f424cfaa224fd92bb853cc12d4ea4ceaf655b2cdabc7}
\pessHexLine{a423f69b1c961214a7643f40514c8e6a81d9f2e5d8b25439f4495eca45becad3ab2c5f2581a4f25dfe1ad6abc553e7f035ff914746a36594a3a19e26e72fe1c90068948392577ebe2605f30feb3ce3599504f8755c69f94d8ea6f7ec81abe00308b9a8421e5425fbdb23fcaf71ff358fcef8ba8ad9bdfb706f90e55994afd69b2a0881c9d266ea491a9425ae75b00d8a84ee3bbb92e5253b662f4010ecf33ffe}
\pessHexLine{8bcb9c4bf84a9fde7dc77fcb8b9c5dce074118167ccb9eb1e313f6435265285b787634ca4b57dd0cf0a6f4a51f78721e03c7cee5f1c9a56b862ef8523b1638337332450c9e75a6c325b82b187b369ade1b3ad968e28e260fdce1f47d48c6779ac0948020384b9980bb3f13c37f7a0db3bcb95af3e147f6ee49be5acdf82a2992ec9cbd9e0b12af91c08031e7de919af7c81d3acef4fdb793a36364e0f8b52bee}
\pessHexLine{bc9f8eee0b120b14ebc12426a37ba0a4a13311ff8eee22996136ba0b348184f8e8ba82c432f980ae7920896e398da6435b28d9086ed94b108b43fcbdc31eb328cd4bb0d08ac09d09f902c092e920cd2a06dccb36ab103c2ae37c017692a55784974906630629cfceabd86355811e4284180268a13c01ae09782050c4d586a0bf57301fe85a8c07eb7316f02fc8453f466601469a96e636dcdf95634111a53718}
\pessHexLine{ac8b641b541cf9c90bbe6204c23e12604ebc0059e1739ffff81ffa3130c21c2ebf147ee3fc16dc9d5dba2050902743ce3ae932872656880b372ee52d0654721728a845c13d520e7cf7c37c0392f0e97f3183bf44d65acf0b6de03eb592f0cbb6419a2c0817489c3be96d7a3b820f1cb7b2ca6c6e4289e301cea3f7af08800cfed96448173667501b3c1354f0b7e2c5bae095001f548ef4e05fa93ba8a1e782db}
\pessHexLine{cffff4cf5a68cf18c185cbfee75fd1698509af914e4db6e249145e6226b4261798738944225822ae96ab8b4a216633749ad4a513a43013ecf238cb2aa8a298e528ab989efe3d0318e4ece4efc06fe08377e4cacb65bee22cc61b86357c444bcd598312706bc20062e2d21ff0196566b8581fae8103f4ac59b0ef9054d44273772c9f39a1bb8c292a4e73831ac3f6125d68c04473c9c7610286e0ac8b1c5d44cf}
\pessHexLine{2a4d94e4c1c22b98390a4ad86fb51c8c14f807b014bd48b580f17850974909fba870f377c8bfd778c0138b25767c7ccad3eaf3c16a377c2eccf955c1d71897a185829fc2ec41510457121d4a5e6c2d330d160bb8567a0c772dd896ca3cf370e480dce6ce961376e5b48b02f192851c62058ec11e1ab908081745b0f340a551ba59207805260694d0235c04adea507c50b626a0816cb68611ca14d774733a745e}
\pessHexLine{e1929f07658ca1c4982019b64cfac60c8c81a2734060a5451877cdddf174240d64321d1a60d1486ea80a2c074313f132975c39fdf1fb18b40683176d1072c7e00710202cd8bb39fb295251c24bb12258d8c736de0a79fae5fa7081d20a2d7d103fc888f60ebda883f1d85e8a9c8cb597f4b594746b457dd42e6ab998118177b3d67c7e39379b0544809b352626c13648528ae4a45b046a4717f9882792a25dcc}
\pessHexLine{337247717380de5112b6b1c7e49a44053d0792ae5a8643a91610fa710351f73201f38165fc4ef24b427c0d23ca3164488bdf91b7352d84583dc8440482c670c7e932135746ed571a6cdbecac2504f5aa12b4c8801565703d843665700ed8e88e9b1644ba04ec013d765047fc4d329fac8af9eeb802299688cf7190c17cd3a10fa42112f447f0bf3bf271035af1f360d0145e24b29cf2ffa4fc9417ec315ec97f}
\pessHexLine{4f68f52558d5202ac6930d8fc13a5308530542d42881ccbe50c571b055de06976ed074afb0d4449135c91e71c9f0f160f00332c58ebdbb1598781d020c3749baf031569c1b63d5a63ac17f7af04dd830ad718186da5401ccd1784c4858c0e13bba3757338478cf8ae7b5b260409662d4004297181a79a41c2ff4160bafbcf421e0c9f8396b32e9ce45ac1a54155fad6f08034e554aeac4c00a3b7a742a3dea8b}
\pessHexLine{a2d95b46b24ff1f9efa848355b81def5536351b262ce7293413671cc9e411cafc243c934c66e53e03730744f591cc2d44f45ec88cfe6140e773b81083071d4358eaa05afd72654760d404949ea58f800612ad4b195a188c134c8b9899715a146d48ba3162c0ebbf6556b5ecf8891825619c75ac18b3542460e6a5047114e72e559598037e881c0b164c36b45f8eb4d197bab600d9f3d5196f402699fe22bc1e5}
\pessHexLine{a9298c00096919a2c245218b9c9ec61e681ad2178ad56dfde0974ce39225539681114ab6d72e2c531ca3b680e2823db8c7006cac946209311126574796b916abdb9baab24f29209b07cb303b755eac9a864a9c2b2bdd644bacf2a9997ba640735ea749057ffffa17827463a46ad5cafcea7e38178ff4a67ba272a62a987d9210eb571541aa007c9109e083fb0c80b2cf77730f6c17acb4437d783f3c3e0e4bcf}
\pessHexLine{4ad711c53a5453b30d90729aefc0361cbd581c527642991a72a38184f542a934134dc166a66c65fcba528c25b6bc4c04b66b5584e57885ae7c6babb2d27e40b68da8b8018726f74fd21b53ff88126a128c2900bc535c797b79b69053895b1ba5f6362f817d5d278f647dd82c7a9c953b48989c6b255053913f4b6829c0eb78969c67aa6ebb4cb2a48c8d18d264593d0d0ac07bf8ee743e0e1cb36baff316c608}
\pessHexLine{d718c44eda992d31e86381668f255080a6e0f116ab90217982eed3392a0c52d81ff8e20d175bafd0f309d566ae95ade9aa912d44bd4fbb27adad067b676d3c92dcd7b29834d84154e8e74b9f7f806db122b38260942deb9bab45d9133af1d660a34fb06a258a405e17173dbb20ad8ae29d9745720e169a8e8b4de6819cbc56b308fd4332e7a120d4e7c6e322eda5895be52a790127c2ef32a19ef1a0c0f22188}
\pessHexLine{9f6d4a51fbe6424858202f12d1aa2c215766a841c886173ccaf1e6b2c85754291f44a2415882b299a85989f6632e19bb434573b62bb06055b07570553248d821b720e2581aa34981bcae5981dcf6efd07533fc2577695161759a0ddf71553357f0a776edb10b1f9df30d2f4bdd4aa375b8069c4d59f2bab633383738806b6ff920bd9b11dd16a0c47325751bce89bffd5bff6d5c4dd467f96118d02151e38e92}
\pessHexLine{59af5331d21fb9d7c3af27b7a6a4e27e55c0c8c64e38afeb81467f35daf07913f127e0284f2f3de460194010a7586aec57a29627b6320b9f9b2a0236f9c06a6eeae6a243dd976376f968fabe11206356cd7160e33a588a826d0ac66084b69c939508b455472ab74c6a3ab47b95aa185322482111a2df7e0e7268f6884def3f184edf6743a7def0c4049b39d81b82e57cfac387cf9f3e095ebd0f8f2e3b7a6154}
\pessHexLine{8df041003f49017cfc2a6be81793729d9f555485996aedcb46d7b75e92117517bc460b1315365cb203cb82bf7e81fd67087374eda5dc528bd9691c5d18538342562933231e369134b050e8032e16e3244b59b14cb1f4a5268d335ba4280bbbae21dc04230339c047f0cf1673486a21e9cf1ecaaa9f9c6c264b006370735cc21a10c5a929824de1c2156e14c982bb568d4654b8b0b76d14aa7adcd4e2aedf783f}
\pessHexLine{6d08d71ddd479ecaad8e07ca6db36a2989ece9a0e33fa687de6adb330c37b77e1197086298d6e06283c5c25f6dd2b9a6ac2e8204e08f4868a2208dec5566cdd5659dab92ca3807bae785a9d943ba81e932ddc3febaa0812a0b6400803c0053c883f8b3acd87d361b0cf21578913917015b56cbfba8f4e47f45f8e9737cdcd2ea652e5566532e54f79970471ea0e01a11491fd219af41d610c02fc019b292fa6c}
\pessHexLine{196e64aa0d893cd2228019cbfe7765ca8507949b9550cf2b9a88a23739a9d5cc74699c5dfa6b0fafd7011d54052204ea02ff124d59528725694e70f01388e1207ce08443e53882380fd080222f7534e0f8c4deff17c727728fa51510213d63daf06d3ab9a1cc66773bc7b6708034e389caa867a9c9c3155e833da1b95b85573a45e28f2640591e29f1658157794894af567d7e43365bbbd7b0677d6fa71d5dfa}
\pessHexLine{c940f451b950386a5e6c1e620f436b04ab6fd601e984c157af026238718a3bbbeed3980a991a7cca46cc99dcb5bb70f6a99ae63ee22aacfa3793406301f682bed5f10aaf8b86e1fb0b651618831d33d44ad981d774e0a306d13807ed31b2adf0f3364939e159c7111a7ba3d3145b9b2af1a003042143a15ea0ab6bf868fa675d68a2c14d493f3356029621d9932d48eab4eab58f584d49f0fdded039537d6ca2}
\pessHexLine{5bedfa7ac67d856b6d206a405db1c25fac72af082445665bd167d28fee38f4f556f4506ae1f49e165ad338815e309245cdf3417d7d0dd520dae152f7b4bfd7aa6155b9637239c4dcc85aaf8c92fd550ef8109455d75952f164c7e4522412801cc7a975ce8f4f8c3647adb6b7d0e4c7e3ef913dc0e79867df97d4fd446a422dc8acafd54223e9ae2f47cf8d24c0cf51145fce00add134ea0f16aab1612d590bcc}
\pessHexLine{0def9ec25d8470da0040899ffff4eff29945abe1afce25a82d42e535380f6a0cbc6bbc5a172801e517eb5ddf61a3f64123cb23ec839659d3311a6785ecfc52b887ffd0da3c2cc61e5afcd2b60568e0771daf127334ccd19c182249679af5decd265652082820687474767ab904bd1ddb8358b863e3c3a826191966ed69be5954bea00d27e7d73db8bd2ba055000ee660963b776063953c6e0062a8cc91022ca3}
\pessHexLine{91643576476a5b82fd486e4b2280751a1182489100eb27905868532bf2859ac08a18c4d852ccd18c8cef0151bdfd9c01981a64074fea3c853a2c2d539415482c426050e71313bada1048ef5194c148e77bc27447d37671af566c6da8ec762cddba6e001861ed891f6c56dbeeec59833d6bdab90da5fec81fe25e2cfca4d9c42eb7ded9da047246452813c838072d50a7d51c18a815abdb06697bfb5f16be380f}
\pessHexLine{f0f071dbe3468784635df158bd4d66b5c332fea1227cd19b88062799432a34ede898d98ef6e09e0cd4445b639b5457ae8e45859c3a229c1634519cea2ac6be103a0f52a32ed1edd7e561ad2a5ba7aa13857015e29240c96d1d8794c9a9ed3554948768113f2f16dfdbccd2e2d521ca9199020faa3847a32364c237971f128a74b5bb4cb421b616ed22b7537d68057b3938736d73d22db10e786f981d104fe256}
\pessHexLine{5c2ad19e665678eff3cb66119692506c68e0da3cfa068ab1bec904952e6873046cf16ccf315f105d8573616184da10b802eb5d180289776fe7a231d07abf6b7c0ece66868fc01aa23cc9ac2bcedbd1d44525d9a6f1b65dc6a4c8906f81a4f59648839b31ddcf4c4dbe97113952986c8b2975d7c93a78cbba4e99d4f9a8ed0276726f655f5ecf8b5663f13287872c9066e8036a45e0197e7b2b2ec25e2e3ee44b}
\pessHexLine{d098f808cef9043427af67dce83259cc0f03176c99ecc595fe160996acd33cc288ae59e1ea4ae3bbb53864757c3830559f99541dbf9e8aaf3d6cc94121edeef576d4693bd79fdd2ad73fac39326f6e6cf9450d94481398add720ff96d8549a79bedb53f6bb14ee02510564e876e0aa0a7ed822b7604eb4cb9a4574792e4946cb05e5c676106cb23fa7eda67816b99d9ed463bfeea77a200c9dc4e0193a8a8e17}
\pessHexLine{adfcf25c7649bb9821566f0928c3598d6bd316b8b0da0132a0b9b0acf6a19500d62ce726ba061eea80a1b1e16d0b2234a8ebd0aa67e5ed6366543cb5d09fbecf2085e67242599aa7b7f72e103c270fee7e8b51c0d1fbe9bde164fa7e727fe87c2b4bf6778f5cf8ee2a99d5c2e90b6f367fa8eaf156ad9e8a06ed4abed022beab7848c472b0661562953178fc81660fb47a2d2cbc6ac6f4b2c92c722029045a24}
\pessHexLine{b82286e6a1dd661a4dfb2a1361e99d7a353cabc50120a8daf702e3287297343f9ffad52e274322d06c572a10315f88ba5e36baab2f9972a4da310df770b9b3517176bb72a22a8c0538cbfe770449b768790f8667a3076e875bd291f8c6636096545c1595b4e63d05fbb2034185191256a544e5973c5d76147b682acfe6988a43c3964c65b381375b892f0e6b25dab45fcc1f36096445c3845e2813bae9490c94}
\pessHexLine{4afb610c8f4c800f537586526df1d3f563d639fac47921032fe76ce818250ee1fa5dfb1537f19f8c024c240a06f9561aa4babfadddb7adf3ad1ea7d3880b457daba86f89fa0551774d98e9eb6745ffea8577e65d785b3be6536e83e9293e37efb00e293f75ab856b516f0dc6a9275433b7559311e320c345e0702d4546876bd1c6403204894f8e34cc7d0d53a77346aacab87de90e85385679ab55f910408c2f}
\pessHexLine{25748690c0af361394bfce2194a495c6bf20cb3d24cf9db9badad3f1d242e465975e16cd7f76e5c03e58f9aac897091efa782c5f23ffc81c5e7bffe03116064427da9c2c773e7ffa43ec39dcbc080374400e18a3c8ee0520eba7ff64d4f2e6ed346d2de8fafa9496c5c0bb67b02cf8c41ecf9983088e87b7908d88d5182141a905387aa6358b5c39f0847dfef37f89da2b08ab26064f5f2e96e9e73fff773f8b}
\pessHexLine{f49a03b077dacd605b5a4bb8f2b8718e59bad44f660178bca640e7522be04c884d14e7a977bff5f4f2966cebca01e61150807853432f18a8c825536179157ca0430540693c6131be9bec88f97d972e4c5d8f4442d3606e8223a7a2eebca553d3347aebc2c8bd521205b33d76a40e093ec657920a5b93b2cc44c945873c6acbd5e7f70ba363f2dd822f21b8c2c5ffbd2f9624398225d1cc78220757a01024364d}
\pessHexLine{73c7aefb55c515f56958b759d78a4d85a93521497372bad9e6f83dbd1d09e34d09290fab20c9485b4901997801291ef0870b8a75a1b28bb15a8d18148c09a53869c9c74bc820e5695646d31283aac742e62e9a5058b1bcb2ba373d1240a66c2150bc23c5a0e057db9810f3441076ad7e511f5f76ffc7ef175efb9d74902272d66f8da290d6b0c665bf3db6ac31e872ccd0bab8ecb24efd06c1f246eb941ca2cb}
\pessHexLine{05609ae178da34ceba7403e9bf96d576293d9687696fa1f2a5026f70ed4e3bef525e6c1fd6bd49714db5850272fad5a65ec3debf1be14bf32d85c5374247dfebeac727f8b2fa4d085a5b1b1e49414b8f257aaaa945a93646acb96957919de2c3de8277f6ec7f9d471d1a56d83ed6208cac21ffc101071c64c90b26316fa9d6df7ec37bdd871e8455d8d2766834e0ee743cb18e67d685ef750d9fee95b6f8b911}
\pessHexLine{69c35dbf39b247b0b55eb998c2c8b515c79009749cae55e5b8b59af6964d983634e1af8a89f080859f3f7d82d41d3faee907998e1e85ea30b4e6ff2bbe1f1a22191d86d4c5d4d326aa5be02d5e3aea91685f27a66ec00255e9c65fffd2ee085206268ba7146363188d929393b527144144cf4d1d34099d84cc118d152e5a2994e4e36962929a9e43207cbe674e7d4bbf95d7400df3e3177a2fae0d47ad4a63c7}
\pessHexLine{17736d27a81bb2fdbcca296e50834506b42003c598624592c2b629857ce9c367c4c56de76f30e53be314e6f06bb77bc843115f7630b669b1073624b42789c2dd0c7fabaf55e9744ca913dbd4cde6b424d9ace1d76cb9091556d61be2dbaca046939e5fffbc32fdb43e6507205f231423c44ebc6b05b3b7b4955a87e87223ced2feb21a762add6e3ab8dfa44f73d56221e91c07ab9ef462dbb629560223aa5e89}
\pessHexLine{495855175486994bb0f8ff212afabd40fc81c3f2e44856066eb1e629ae19e30c8c996efeb5cbff05504b03041400000008000000210016b94eb9750800005b18000028000000486973746f726963616c2f496e74656765724d65617375726564466169724a6f696e742e6c65616eb558dd6e1bc715bee7534c2e9a2ea5d51a5cc409205b012cb58593c6916aa52850432686bb4371eadd99e5ec50149906688b}
\pessHexLine{5eb80f50f4323705da02bdef7dfa267a927e676676c9e58fa418a80d8abb3367ceef777e86b2acb4b1eca5acad3632e345f285b2e25a985782d73323f25f70697a721fd5b991d752f1e24cd7b6eef59e1c7dc4ce4d8e15b36065e07064b9b916961991e91b810dad98e0d9040bf82b7236860856e8f9d1c87085756b2424f45eb0919ea91c0c322d15b3b2147a66992c4b914b6e45b100073b33aa260e054425}
\pessHexLine{ece8494ff152d415cf04bbf8f9e5e52e73be043bdbd39550ec6742d5e254868717c535ccb393f22b3edf58f986576263e9b5f89dc8ac843517468ff84816708fccceb4b24617ec5733aeecacfcb592636dca4b5dc0762f34a8f47aa65e8b5acf4c26ea66eda5e0792195b830b2241f6e2c9fce72f2e4c6ea371323ea892ef20efbc6e24bf2f1ac109bebce0b6c877bd8056c35a7d2d849ce17ec4c1be3ed7c91}
\pessHexLine{41d3da0b713497c045212e39fdc53179a3ada761af34447273ea020a6ffa437586af9c9dcaeb739ce6c052dd535a65baac66968fa063ed2579f2b382d735a18d8075c4ce26227bc7ec44b4c862a517c32a527b8ea0b8ed0cb0b1d8ad6725e32a6723698f480637b2066fa7742994e524aa4ed8b9029438c89deee359c1803368c4326e8c4470886921d435f867c25839865256d40e6eb9183bf15ebb685eb363}
\pessHexLine{f61580c0eefefcd73e8ba678f54fb70b3cbee2f53bf6dfbfb9ef3edecf2b07a0e837d22af2dbbceed3364eb0e3931e8354cb0a3c06f15f10451254b95d24834062f693a420916376c30b994360910c4eac990976f7fe1fcc342f305081ce33e3c40cbefba558805523c6ef8db6f6d2764f4c69534c67bc3895d61fec525c6b9d13cd47628aad8f3f663c19fc647a7232a2af962a234f0a5276e5153a15dd7dff}
\pessHexLine{cf611c35660e6112544f923e7839f392c1ddf7ff8a1fa44a41d577d22238c6e944f6b35a97a2152e8a5a306053c445921e1a7c383e237ca07b7af819317034518728edf77a60a68d2857a8083afc486c780d57d0c2e929dc093b4e36b32bc9561491330374e4b2d1025c6a001e3517187fd3728bbbfe8977738c2f788efaebca5ea243a947259b116863a7a0c742e0d2c63ebc9f6a5d24c8c0a1980e09677e41}
\pessHexLine{69db2cfc34ce45267341ef630e770ee5783c04413cc20a3d8be915995015d2b2e7cf3e5f7f8259435e14bb1c3ed7e6c7e7e22e5fa7777ff9fbd38336a10e0769ebd609bf11dddcf462b712d4119a0708d33d816aadc7f70fff614adc5a3661279f3be73bce935b971c3b013f09a9eb08d7f2ba516095dc8e62b49b225d51884e8a7ba26e9ee7ad15cf189078cdbde2dbcbbdcac81b9451d6848f8fad30c39a7a}
\pessHexLine{3efb1692f57af8be63df4e59ee03f81d7bf3b5f8ad309a4daf5834c1e2650920348d2ef163cac247310fa9de86fc827a45083b3d030e6327f3d86be0db19f30ae42ceaf29ed346dedf5cbef0cb4e14dbdcac4c383449520ac9c92a457d49722a7981115ab9cc11c0699f91ca016c7a6439a614d4361d2f51bf686382f58cd7e84fdaf53ebcfede952cc0033d105308cfa56fa7b4e3849a063a546887901f1c19}
\pessHexLine{b94e3a73a576990c12a8e50a08047ecd6d52ce8aa112c3a5231d2d7c04fb7bec045f6251193471639144e124d4be57f49babc788f605e343658b5b9e59572802d09608c923595508cfd0fd77786986121a6ec3d8a1682c507eac607a8cf915c95dd158c44aa0ad66238159d0538fa996fa76d3ce115893f5c4152efd70edda06723b32d09c0c1776e692c3438de1020da214d0d81d0604712002753288e96f7a}
\pessHexLine{48c98cffa1dc5156afdea8b9919a61907f714d90bc57d9cd3c7de972724dd1a503b22b1df45ad16b0041b38449d8559d5d418a723731559d48f5ee4577f5085c3b995de8dc03daea3170ddc372be6dd97c6518350f18369200ea78a65cf66e8ff75c252122a186548d5fe6046f5ffeb2768a3fe3edbe6e3bd01c51432413147fc084befa4fa68416e342d1b6d8f5d0a3377f60f49d4a1d147936536a6d3baa70}
\pessHexLine{5037daeba83d85f7628d627796379ba132ef9a99d6f58cd7748bef09841b5b5cae60319739b5b90f73d5d60da1c9e4ee3dc1cd051121ca8dcabbae7a496d45b572f4334c8ac8fa3a4983f72242d8b2e90f9d3ab23354cb4057728b3b3b51862644ff568dc8cfc7837ebb119a1fed857ad770a472d422ad75dcdaf4fc81488b564168cdbf678c5eaf95a82974c96fcf05244e764ed7ad9878234d620a4f988929}
\pessHexLine{0ae13130bf6afbb8d839833c8cfefb70dfdb3b906c627f7386584d7d4a43b11ffebd51a8fc9572d333de31de2d6f761c88c595bf383802a5f75c3dae7a5dacaccdbb777ffae3d6c8b75f17d4e5db452ce2f5e992266e269a99602d82d2baab4821c6d6c9897df6b90a3c2465c0282c95bcf22b1ec4f1c66def6a1792fdb544b5adfc71900ed94957ea63367d9ebe6d001a8a77df0dff7481e9aee3eaa242f8fd}
\pessHexLine{ade97875e538297deb6e5a7bdb09c02c3d18b99f99dc255e3508aac9df24c4c9df3ed77f9bb2e72c7dfae941fa561d80aac3e46d1ad81877b1bf7bff87dbbbf7efbdbef1ed73a4eaa3f33665308cb41c6394d386a9c3f49383481d0efa87834ffb075dc1dddb9af33f5d7128079b0b8ee3ab98f32ff9d1fbca9b4bda4edad3b577736b3d3938c0ddccd91b8a62d819f2aa122abf62dc12cfd54dc831a25a192d}
\pessHexLine{b7cc85c1be96fe5f4ac083658026e1e5aa0cec29e30f15f0109ecf0e10904f5aefafeeb07b2e8361c3b531b0d6ef567dc827fd0df15acfe1a5a75b27ca3a336ffb23c0dec17723f9bd3157616375e3e23c1ec6a3513c6cee5d370d4950fd312d80d80214a0895c3370cad15d22f2aeea37fd77487e25842cfbfd0457385537b09950fe0fe0dd6d88d3e489f8a0700d2b3df77c57c367c30006150d35cda9a0f6}
\pessHexLine{5fa8765e8da7289a244f15f4133efd9eeacd226d633a1e4f6a5436409b3e0ffcc0fe3f504b03041400000008000000210014843300aa0400006e0b00002a000000486973746f726963616c2f496e74656765724d65617375726564466169725469636b6574732e6c65616eb556c16edb4610bdeb2ba637ca9699d8682f069442481a34409d18b64f310c62458e443a2477bdbb94aca4b915057a2dd05e73e9a1}
\pessHexLine{fd837e8fbea46f774999aeacb60e50c396c5d9dd99376fdeccb2a894d496be2d8c95ba484519bfaa2dcf599fb0308de6eca528f4a0d8b5eb5417159f89fa9dd9bde7a248dfb19d682d56bb37391f61a3190c9e1c7c4193d436a2a4a2cef8963312eeb8a199d46473a659a18d25e5a293a8336fd36c9ad216f59c4a31e592169c22483cb8c09af5ae29cd859e3365b22a6a61d9502a6b637593da42d6de512a2b}
\pessHexLine{257461f02867c40bd62b381669ced9608a43785c4a9d8d002c2d9bcc4513880730335194009a69b18ce9e0c9a016151b2552a6d36fcecf1fa2b5cb572aaea95d77f6532de75a54f4c0117ac1b5e14939077b36afcef89a3df6412d6b07bdb1625a3299d63ac87816589a588acee898d63ffc32a4a8c0b797454dd1731cd36cd9d7d1c44aca92ce86712a7436c49e0797e9783c202a41e7025f29da9242ac3483}
\pessHexLine{44769e0e2f8b7821caabafe339db17f4142773b16062785f104e47bb308065d6af8c7c337348f5ac1c523174be5cd0e98a0cb444978bd17678d42bbb42a0f5a7df1723a6f5af7f3e3a8cd2288ab6abf5a73f0603884b6aae3a2213bef90c2e818736a538a362fc28442167f8104a952b3a6fa676a538e65b0b5b60a2f5bd930faf85ae9da2a501ecefd0866d16379475195dbee6b7ac25dd5c51943b6bb6fee9}
\pessHexLine{b7a5894baee736c75e09db1be55b267a7b2233ba19760976d28dce2b5196e7ae6d9a92e3d0ef681d43080417192b9bbb47474d2727a72cda048ad35c4a8366c56aac91c83f32eca34720ccb0f586444913574a6f8ce810ae945d25a9e4c4600a6175cb65b789a2d7c2b6089c27cab3217e42945953a322e367fe2940570e7aafbaedd2f6048cbb0a282fe5bff104b88e9376516d6408414ad3fa04003fdf4c4b}
\pessHexLine{9f8783567a06968004a297237ca8d102e2c52f506f14dc06f70afe9f14d0e5174a0dde488e3dde4e1abd858daabd82650d655fb6e747fd3323cfec68379b48c8353ca6f95cd321be8113f486af832b0fb4830ad17db24f3bfdfd67d53eddbfc7bc172eb5f7cc6714f4b1854434be15a90d794ef4dce7d51b4adbbde38699bb4f0fe844dc16555351dd5453d6ee7273f7d8813086ab298877979feeae9303930a}
\pessHexLine{5c80802adca341550730884ca0e898de3819eec2f65e5581407fefb931038056cbf2b950f46102822f30ac3e5284fbbe349dc88ee9432bb88fb4fef1e74d1126a0cb3d6301097f4fc9c8d39138629e6e2c6e1e5430fa32b7adb881efe2fa587bd1577b556c8af7bc7f34dc8fbedcdbdeb27f38dcf7a7db31d1d4c522368dba6bf37e3621832888abdf59ed9e642a1b10b933e9bb94bd207b3977fdb3154ca1f7}
\pessHexLine{0e8ff6a685edd9369d830668df5e142df14ae009727c09873cc8c58db2f7e8e7046f0649d810e8cbabc05f917714f61af10ec828c4beeaf02d129d1be75e2f312ae0bc6aca446459d8106e2867860921ddcae625a1f79a17b7010c8084acf26ad8f3d0d603a5809376b4603f4a92f8a7905b04ecb8af2d323261683b30881afecd2c1d1e6dae00987d65cdf1b857ed613b58a3d9f1d8d5fcdaa5768fee50ef6b}
\pessHexLine{ccb8ce53c555e2ce3a1140055c67eeef5fdff4fe02504b030414000000080000002100b367abbad10700008113000024000000486973746f726963616c2f496e74656765724d656173757265644a6f696e742e6c65616edd58cd6e1bc911bef3292aa7e54823da62bc3a186682952dc35e6b578aa445e01564a239d324271e760fbb7b44d2d9003904817d0d10e4b8391848f21c79133d49beea9e199222a918}
\pessHexLine{394636343355d5d5d5f5f355b5b249a18da3579975da6489c83baf95932369be93c29646a697c958a6652e5bd92ec98b525d48ab4b93487b6544225bad4707bfa0abb1a4425b7730099a265239cab0c41446e2371929524b0e622271a5c8c98a4991cb940a934d4054692b170399db18a289be95c692a0426426261895bcb794b998e53cdf54ca66da60d34458fffa9e86dab4dc5838aaec48c9093392aee32d}
\pessHexLine{54c265b7b2dadaeb621d5096296116101d809c1a31a3b1b8952d3987adf9c20b4db239940d3395394939244a8bef416016460fc420cb33b7e0773decd0c1a3961213690bb888ce4f2e2fefbbfa5b0df7b4742115dde31c97292ca61da1a12d81a869afe0e43c53326808ca9f6b0387b94cab6f12885a3acf6eb5abde2f2722cf1bcdbf298572e5e40795c18d934b9d230af4422a2b8f33155ebec947c807379e}
\pessHexLine{9c8a59d07f2e0a698e33e3c6a958dc13ba02ef1ee942fe2e5843e7b5d3accb92e75a39a3f3a0d22678a4749c8dcea05b20036d75965c58cbd9d8b2d2f575e1f54cc4fc42262f64e1c6f4cbaf1f3fbec7834f8c1b48e12c1d3de69f56eb5698cc87ba3db3a42d3da5531841777ffa6b44ed293efddbf5f7f24769344d6f5a623030f296527ada2323d2acb434b39d5caa911bd7cc57cc0cf5b20097a6d44ef18c}
\pessHexLine{5a2da555a2274559a5971c9275b2a0f6183bbdf2a211dece82c5ed9af2efbfb11950da221cc325631a770e69061f82f01341a9a4deafa8cd2ff161e48956a3940cc8f822ca91448e2300c3c69d6e432b98c08cce61e716be6ce8be12c12b0cdb10cc8774258ac44634dca2967f0da32b17b5271a09e4bd4245c42aee7efee7f7c2752665de57b2ffc10ba15860df484461a74ec5b8fbf95f0fa9bcbe7958652a}
\pessHexLine{932c95bb75d28c17af257a67b63c5f23a64bc7821b552754a702240ad952d49e9905cf04c712b593a6d29e8b4648d7794233241712ae63cbc9bef68fe811e23c25b31685f752fa00c19e8e500b1a968ae60b0e753829b5e70b44e3b056db5ba622dd7dfc07796eb7a2f4f42aaf321412dd667d6f637577c76aaff9eed3df5964459b91364b4bc9f93e2cf3fc8d5c547e62f1a8f710bb1b05f71f1c0045168cdd}
\pessHexLine{807c0b6757200f9f2f281b06902e1d2a08955080b56c26b6f44006d508c6a8e3d5b5b1c47b11022ad4c498d059a42f9ab8bb6711d4b3c236f19cd541a802ba7f78b4d76efcb2df7861ff1006a3bd488d06e78bb88f4538dc7a2907237c8d871da6348e50bb3d3ecb7a22627996365255ca8cb71bce4931e0ea4b1a1424d2032780cda80d1d7f40d6fb5a6719744468ddc40b8bce4ed76c5cbcc594580cd1ac2f}
\pessHexLine{7d7fbcd902297eb556e88941c503d5d297d32fd9a1d2791de08f331e0bfbce94325e695461ed39a6819b7b01f05dbfad6ad06e0f33c7803e7dd67d8710ee237851153d30f102de3dfadda7cf2aaa6256a085436259133d347e45db9201eaba7b03df688f794f15d54af8d0bc8db760735df4ae4bcfa8fbf5d15ef79dda83d49a92775d28e6b90507faf8c7f9ddc78fc1da78fe6c5a6df005c98602fdf4990d1c}
\pessHexLine{62824159299fd2f81de1ffdefa964d5ef1cc4367508e2affbc29c3e08b24eae7b25fe819f5f16f057febf5a75fadfa6f796cf672d8c9075c607ecad40888a7fe872cf6874ec6428da437b6ef097e5cf366322ab09d7ad8cf9db712b36986d90f03dab64ee92d1fe852f90ecf870c1fc1a3edd0923a85f62ef719c69914b225849b23f6e11e92bf616575001aea2553d7bdbbb4a160efef049f10d4d5485e36c1}
\pessHexLine{e31f5114a8cc76dd25e180f0183a280d7491a64ce787c94663c7f102aa759c11ca566a821fbd3844d997d4af24bc2f57e3b76daf550be92c5a0d5677afbfff5fced75f95ef7bd21b9c1323bd8fc9261759fe662dbd2fbd8cca79a847e25478e557c705f00393c2adc0145fe38800c414aecf43fdefdf2200578b42fe81ae5f623ec71bbdbda1eb179ce43cbe9d4cf9bbcdb2981af1fb2dca55bfc7c75bbafbf3}
\pessHexLine{5f78a82deaaaf498858dd2177ca3e02510ec710b3badbedbdcdcc70ccbe80c60ee40fe682bf48768430d0326325dce0b4c1f60643c4ad3106f6646d78d159540bc31c7776051c5bcd936ad0a33f1971586d9e30668c70c515c2288c16c0514ffaf01b88a6ce58e1a84dbeb7d0efeda68e9b8cd40eee8c95efbcb4039da1ef33023f770a95309dfabcf79e8b51d4e9249e1aada4fc65a5b06698b7dd927a51aea}
\pessHexLine{3ca50d2bc1f20ec753c9b963905cbd3b9c54a88f2bb35f7a329749e9bb747581f6e9db87a35e8610ad069593ba1bd5a3713505fe5632e60045a64f7becb76a4984b4c2de2b17113db0bcb9bf745fe1b2962ff7aaef493f7ea753763ef6799919eb7c91b5cf97933df43fc1756f6f65d88f6a834e3ad53c59a98592212bf1fe3cdd54b47a23daadd7c8212edfdcc6fcc5b7c98fa327310f9635a0f46b026f14ce}
\pessHexLine{0a02c2691617186cd7bb7914ffba1f575637b67ad930faf836bc9c84eabc533bdb5444fdfa76c4f010544d8419012ef33801aac8345cd2e3253086490d83f9c850b8efc0164e99f94ae75d19886b33e6756a5569b5f4d00f2a7371a686d2bc56d60995c8b8c008e97d1fc5cd49c3f5f6b1f74243e424e75b1edacdf2303be1701510c3991f42406f458386cbf97428b21c92314b5792553cf92657fdbd01f029}
\pessHexLine{3136ecfe73cf7f00504b030414000000080000002100ffd3cb872d0600009510000025000000486973746f726963616c2f496e74656765724d656173757265644d656d6f72792e6c65616ec557cd6edb4610beeb29a637d2a6693bc8a170a1144e902005eac4807baa21102b7225aebdfc317729896e0bb44111b8b7a240cfb90468fb5a7a92ceec2e29eacf28daa24d6c99bb3b339cf966e69b95c8caa2d2f0}
\pessHexLine{5a285d54226632fc22d77ccaab2bdcbee059513503b14fe6823355573c795e2753ae0783e3a34fa0dd3b62495271a540c52c57801f9031cd2bc1a4b8e7302e740a4c4a68c5745d4aae80e5096d0f541dc7b83da925aaa95b3cd050e4310fe1ab94b46b922b4b295067cc2745c551b581b890522851e490323ae0f96042b201883c967522f229d479cfb864632e8f2b96df82e2ac8a53ae42383a1ee42ce3aa64}
\pessHexLine{3187cb9757576dc09768953b548a92e7702966853e37d66003942b0a792750edee6bce122972eee0b306e96d2f8aaae2b1c630ac697ba462fc93c073317d5bf28a612e14417e04af1134c20e51008de820021a54899603b32e99a802832c67710ac504845616d6004a592b44960fe64595001a86e74521b94997ba059eebaa016f2e745ad41a4dc5b788a16f304af8c4d8be648d2c5802de42c1197c496fbf40}
\pessHexLine{dd4b3cf2e16c48fb61c64a98d439dcc3f019dc87a7a1e4f954a787f7e193f6f1a91faa3a1b0cd0654c670653864f085a54b6f6e7e869f78ae58fbffae09590c01cb7cceafa0dff9a5705785991d414172a94fe6800f86febec7a4467f08db6dadf81a759c971f14ae480e6dfff629e4a7c498ccebb5778bae7c0470ccf185f43a1f51bacbbd643639bec68e587a7b0fce9a351040aaa05a0502b280ebc19d631}
\pessHexLine{be8c7e48d1776704e8b841e56a0ed71d4433266b1e5895c80a52d8128bed1569f4ea341cd7426e3be7a4298543ead64424d8ae0ad5ada476dea35cca661c1476b1c2d4221aab647b29ad17cb8787856ab10158acd28dcfab7cc3107606df8508508c35c3242c3ffcae822810f87b83bf295f7ef8c35456e7682426932d5f61e1875909e962c356ba7cf743801fef82c819aab015236558a53542261408b88194}
\pessHexLine{1b7d02bcd31cb538108779cd8ec2f78a5b2a9a87efa1413c1a15341bb0f48ba651c37d85d0a8cdcc039259521b7e4045a0de34bbdf422e24f59742c686eb9efd913b8f0ba4e205298914059d23268ed4d8b7595d18e7f173dc185bbedf97d49224d180470ddd40dad03b51a1e91410a866d469999d2297cd9a4f01e145bc1091577685fddf5bd9b0edc61b86b2b58c88ba47340c0e9cf122e35386cf71caf229}
\pessHexLine{5f03156b19fb0c22d72c9429dc325e47900e9fa5861af882c51a5afb9247f6cf44a350afbe622c0ebd5561be65e097338e2cd99b6f09985e049a9834d5b0c52ae4f8c0ce9b0068e0584a363c3da8f804fbd8ccb77374b3e254aa68c57030c584f558f0055518a5dbd0ba9b9c6e601119676eccbce052aa3d7439873ba8fe0961f669d27b7a72727230f7fb6c793674549298c6628930765d36dd996154e4996e}
\pessHexLine{d0bd6044455de1c3dc096ac347524cf0811cf7a84db04ca847f08f7f7c4755f6b44f979d533dd63cfc5b34bd9a452db2514cd06279fc6fe81aedf544b701d8971b0354f73b09e553ff802e646fcb9d6a2dc3fcc7e923499bbf3786d51fcf65cbbcd8f1d85394825697a2fe0bd101243d4a720a362d8e45fa06a343f4e2c0ed1c5a7f0e77417b7a6209af65244babf4d6ad9bcc9e925bd158b43f8338125af790}
\pessHexLine{06d395cecac9a8e33dba2237886fa42bba8523a3ed22ba3d95d2224c61e578516515518f450daf175d7398d74613c165a2b62e489eab16d7220c9fcedb2b3f5d1870cd70306ede765ca1b3f0140f7177f9f01b2e9ee04d02af3a218d2913a3768feef4c9ea048dd8459bf5d5f89f0529fe0837faed18e25934914c5fa016dd18d6e4e9da91de3c262ed6e46f821405826a22377532277fd3cd1dba8dcccc7423}
\pessHexLine{67292bc669110af5254dc0ed23afb35651da8d3d5c5177e0eb5659a1a6c3927353229a8b0493b78bb54c7f3c92249388cd44798ff6b4bf95c53067fa7cac56f9f1aac375b52e934ee5dfc975aa31d3abecad956ae4fea71bd9a3e4f1bb7db9d36d6bdb2fa16770832e6c41605db1827d2b5dce70f1d93a5510fe77073726a23573861377f5ed9df5c10f6d777b8edd88dc98ebd3562d2eb20cee46502bfa0a4c}
\pessHexLine{bb8998394b91e272021b21806166bc97e03d8460f93cea8074f7a9e5fb9ff9dda82399cd425d115375d886459464631e70c46edf57eb3f01504b030414000000080000002100259ecc709d0500005c10000023000000486973746f726963616c2f496e74656765724d65617375726564526561642e6c65616ebd57cd8edc4410becf5314377bc7eb642601447e406189144402cb2e1212abd1a86df7ccb4d676}
\pessHexLine{4fdced897710b71ce001228eb944029e803bbcc93e09d55dedb63d9959252071b2bbabfb73d557bf16c55a561a9e08a565255296c75f969a2f79755697675cc9ba4ab97a5c6e782ed77c240e9d7ec259968b929ff1546e7875351add3afe00be5b715005cb73482a56a62b2839cf14b01278c3520d822ec35a6ca48680c1ba1205abae405782432ee565bd0e476ca1f18c46ac8a2b91d51c8482823355573c8b}
\pessHexLine{ed4734ab965c237006f8a14b60158734674a591de1f8d6a86405576b9672387d7c7edeaafdcca19ca1fa2334b0843dd6c38e8da74ec953a3f5a3144f28389155c5532d647966bedf2d494ed85f08bb8577bf9755662ed5a516e5f27199ca0c9f7ee351ad65c1b42cfdce176229b41a8d32be20ee9e0824ec8502a9e01e3c457fc0f5cb5721049a2539c7add38aaf91850cb736b8bc7ef906dfb6f87622331ee2}
\pessHexLine{f39bb5d1059e3175097fff6a6ec3bd872380dcf088afa0c4b2e4d957fc0af033db78e2648995d585114823983a81acb51191d780f40836c7018b27e3249e84219e0bf0503c89583cc5ade9d8aca6e369381aa1e3374c73e36559f1826c9c6f588edede67a68d18bf678c3864287e15bfeb3923ac604df498254185f10436b0358f87108832e34d5fc84b1392ea62739c4ad5a26c679f198b932bfc86c2d4808b}
\pessHexLine{f63311b130e7cf23a2914c898837b7304833726966ddfbfe0e6d8687bd03d53a17d61b7589317f79423ac7392f977a058d72c716185d993956f246bf45127d794360e8400830a665a97455a7daef3a2834497450041cd84d74eb49c7d96dd8d840b0220c057a4ec704371d4ff60403b1337f21abcb7f130cbb24514438ca6f8e87069f53b8fee58dbd03f0f19167717ce748f6de1bff8e27d0cdb1125b3ebef3}
\pessHexLine{910f1043d2d6ac82033e096d8aadd886c3ca688c29d70a5181de518be8026e1b119a0b295acc3c8eb438d33e4ef37e38369a38ab527bfe5dd3686f7c399841146dc35657ac39ee04310ed31ed7722fbb9f78721d862f3f142b5e2b5b8782dd8286ba8e8341250b5d99eae05cf6b67054067b62ca672bf6c51020b3a4ca32bf820bb2296a999bdd0759f0256bcd4e5a7a08643f4710f4c998e2da598d0db49250}
\pessHexLine{c37ca015b6496ccf9c106baf744fa91e7cab9077443ad4e8e65486e04e5fb35e4a740931b9bdab7073052bbb4c57ac5c6285bf213ea8222bd4d15c63daddac5ec08555d206ecac13c8443351c2f5ebdfeb08e611aceaebd77f1893a8e1c509d676accb738338178b458ca4ecde6ca25513558b7c78b360ebb72ed67b89770966a98706568d3d45338f67d207155189752a322118c61a47186518ebc551eb24ef}
\pessHexLine{a5baeeca7b8b34a8ef036a6f7622d6b8f1e1aa8435d9e6e3bc03b5702e4de786fa046514d6b69d3daf7104b4503f16b60cbffa092ebee63f70f47d317bd73697f4969fa3630a4acd4069bef6b783735c99fc28c210efa46c4d13e03d87ebdbc060e23965a21a4c3d6201892d2ad6268372fdf36f84f4a095603b2aad06bd69871a6786119b11ab09907ae66ab8d3655c437566d028e447208c8f5c197fc99247}
\pessHexLine{66246abb9f25d38d42ef4ce79e96485f7d9bd41b49a34b9d3f6faafb09a2cbe6dc9a9fc46479081e7c6333d935528bd8a2ed4e5b88d4dd1a4e5854bebc3e917d337dcace0ff8fceb4fd7d1bae21041e71fb743ca0d7b5e6fe48c7a25286a939a244e7f9fc4b47b463f26df1a6de25616a52b9e5ef22c5ad4798e6d22ea5720fc37916934ac2c4630231bb0f8ec46804df2ff12008733ea7f0b80fe2c35991e25}
\pessHexLine{423fa542d31e1f7f78d4beb6ede3d0ccd59f04eedef561d20e130ffb5eb7dc25560ddf78bbc9c44d96832cde67c9be9c3e300239620fcf8bbb560ea7c6ae61fa96a9da364299c05c2af48c74359bcca40b33a895f9b1ec4fd0a4b78b0f3be21e482e9f56f0e0fea7fd99c62c5db5e7c8e2c11fea7f00504b03041400000008000000210085f9d8c2700700003a15000023000000486973746f726963616c2f49}
\pessHexLine{6e74656765724d656173757265645363616e2e6c65616ebd58cd6ee34612bef3296a6fa4cd61d6defcc1bb4e324e46488099ccc01e60813504a145b6a4cef06fba9bfa9949801c8220c9290810e4186091c3ee31cfb0f73c849f64abaa9b142553f104835d58b0a8eaeeeaaaafaabeaea62aea4a5bf858195b69958a3cf9a4b4722ef523294ca36576294516a843b33ec6d15c95f2a19a5913046fdcfb135cca}
\pessHexLine{b45a4a0d3871ae4a914321cc33a885d206c4ccd24829414b1a717b14b2b431a832cd9b4c957310791e28a71f72529cc0d385845aab42e80d5831cd258832038bd2b4d25aa6565525582d4aa3e81177d212cc02ff67c154da959425a985a5c209066c05a1157a2e6d9c8ba9cc635cf92c4ae0de1b41290a696a914a78f2e0ea6a1f8dab54944155a3b6276a59d9fb692a8d8101c8600fa027def83db1076be374}
\pessHexLine{7ed8f97289f6f47efa7d3e52fc0bf5fcbdd299c1094d6911b107655a3172ade07e63ab42d8aaec241f61303042bccd50ecf685174d86e8b8f926c5af0c2ed4fc712d35aad5186a319d6ab984fb59a6c9b4d0c219dc7cf5630467e7f8fd0bfce72718298c093da03c0832396be1f7d81b5cf210538ae647a4211575a7c58d84ad7e4b8a0300bf3299e5c23ec2e9b3a684259cbf0721cd4f668aa09b4b9cbf3345}
\pessHexLine{6da7681ec7ada2a4f0a39ff1e83256f16751106056559894ded8492ecbb95da079bf6f6ed8a6167e9c76bff01c45fef928b4473444184d37e88d2ab3c6e7ae8195b20b947d0ea5cac920835507d74eed980752caec35ac0d28d4fb1eca606756cc0ebabd26defdf8536113d3a4e9a468f231084b6b6fbefb272fae0a39172e34c201cdb9fbb286027c40bf80eb4fe53fa4aea018433842a1cf94cba6bc94a66a}
\pessHexLine{34a666f2946ad200ae8b5871b83250f5004388426365dd89c22bfc05e1e951114538d6833214f8d40f3b3cae19a247c8234f90467c46b97cc02c4f17304a74b532d722394d4e92a5c8c7eff7d024baa1f8d243fc6ec442839e03ae6951cca58585b21498e70dd6e38715dae87cc059a8b6259f7094f4182714c9c93d9ac0bba223ce47f2866c39c5ff270e0f549e9cc4b447727a8c46044ba11513d910543564}
\pessHexLine{b06a0169f10f8b2a6bf2c6905d7534be2dbf1e937cabf96517422cb85ae20f5791375fffc04f359a817e2d85453a75e58cdc4a180c8578daa83cf398d470c21692da5b2a7a2c4c795eadaf1894709fce928c39a95519ed2ba2b8a1820ffa9959efa180de4cc8bb6967586b56e42561df9e6eabaec871930986ae9177e46048d6ecefe1021d252770ce51d66462b80bd4be3d2e374ea0cb559f292d25e8155c93}
\pessHexLine{9e89c92b4b65cf055e95f906ae29817b68c4e8777c3054f17dadc52641b67c90cbe2fd49351b9571a6ac9cc8e7486a33eb4d50e621ef23ea1af7e0ec7788ec82b4aaf4b3d7c1e8146ebefd85513a393dc2ba5fb5a4785cb54fd1f15b47e1a0fc9ddef4bf1c7503c728354d9118f5421ebfb5c5f0ff0b59480c8b7be08c097d61dfb340827348326c4912c1bb51c29988cbb29e7d46e658138326d55ad6d8c05c}
\pessHexLine{562bdaab9a5a81357bf3f3bf16717ef3f3bf0f952917953fb4ba84f779852bc7db9227d64fab9cf68797bffd8a017cbaa92592c50c1ff137d1c430f562b03992cc587e263fefcd63aa455622f6bd1ec77f76dcbb3e3bc313ac47bc087041eecc60ddc9d0d99c64ad8138661c933ac6a7355845c4f23d8ea75528f5fcbe21d1e6eccc496378f398579d1eb3e0b4c77e6da2fbdd28ffff3024e1ba23f1df7e6d11}
\pessHexLine{0afbf63351e037762939f6c1d49b84d47e080668c64c32d41bac6ff7067a960f7504586c068fe1051523ee481bfeedaf6d27e14d8917b15a8c0ffbce19fb9ace87179e251c08536c4233927cf3a588bda7cc0770c1bcb10b921b092f8edf8c8ed66da9bf1a2c3b8e1eee99166229ddd94476adb77d94abc916a87e37456ab895c22e6a42edd478bf819a0b44523f75276ff15acdd3ab764a7b2d2937442d9661}
\pessHexLine{ffd80cedd93952f4c8f341d7a544b7dbd6be33d8f4dfb95fdf6dbf4d7b041c3897074f643e26e80ad9a6636bc1d0e9bc6f07849dbd83c78f35db331a2f7099ca30f1cd5d27b5f56bbbd44b177c75e8d2f5e0793700ababfd49309468e462ec3bf8ad79b1bfd078aae8faf93d31de6162766cd4945c17d89f16f504831877bdcd98f3a29c6ba06e142947ae2d2c035f083885f0bc7d81a2eb11f689dca49c43ef}
\pessHexLine{f2643b48da33900751ebc49f9d1dedf893e7e6ebef799fd8cdf4be90f1e38190dfee35f623eeeae4eea86fbb8ef07fd576bc1d1df1064056ee5df4b66c2ed7823266876427fc1776ddd5602af9b6013b10ccd70d83b973311d47f4dae51e3cee5eb7b8fe38f65b76af612a9dd1bb9719bf35a1d73131bf431140ef7410437fc309dceb9559a579a22cadd2d275b6f5024f177e494214a1fd7b1e8e53ae0abc3d}
\pessHexLine{3d07bd7d0b10b8837c44100c114177791ba244293466d5684bf07ca0bf608ea7a790de0b3de049a8f445b47bd33358456d760c32d3e8774888551bf685bda2d2c5cf364dbde31c9161df3b6c06f3723bdf3112965cc687e92bf1d12df320449a571972e4f368e716d1ea9d7022c4dea6718fc8eec2ffd0c5ca05e5d5c272303087caf600fed16dfa3cd4cbb3f1189e78f70c61cfb93ff2de1d829bb88b1aac40}
\pessHexLine{627d1c7c0bf85f504b0304140000000800000021004113357384080000e115000027000000486973746f726963616c2f496e74656765724d656173757265645363686564756c652e6c65616eed584f6fdbc815bfeb53bcdef8475624c5f61adeb88bc4d960174836ae9d22410d9b188923910939430d492bf6ee023d14457a6c81a2c7bdf4d07e82dedb6fe24fd2df9b21294bf67a37697b2be280e4ccfb3fef}
\pessHexLine{fdde1ba579a14d455fa565a54d3a15d9e06b55c9b9342fa4286b23e327753c9755aff760eb17f45a9bb2da9a8a52d2341365c9f464e4545f4873494b6dded14c1baa12495255a99154ca452dd554929e51de48ec55c2406439a0c794a790a2e69458fd971056185982b924a148989c20cfc80a5b55222a5a8a92ca776951c878405b0f7a4ae4b22c04141c7d7972b269fbc93491719dc99e2ea4a23b1d6b578f}
\pessHexLine{6b752c4b5d9ba92cdbb5afa488b354c975ca76f555024b139dc54efaa1368844956af5780a19251da517ba6ade4f729165ad35f4ab5aa8aace7fad52442b3fd119c247473abb543a4f45e6e495533c627a92ce5f16d20844a7ec95b28a74c13a2817ef8fe5f4a92caa84b687c3e1c61e8c34d5440ac4716f38dcd897ef0badf880047f0eaad6111a0dc7dbbd5e2c6734135368a46f8f699f5e5d1632f89e4e0f}
\pessHexLine{759e9fc83c357c60c767e4296c1efbb47fd023ca10a043fec62779def87c6f34c4e7f5effeecef1ffb0d41c29be340850f9b85252f8c605ee08dc287819784233f485af28a77d9b960d9acbce095bd60191c3adaf371b3f1cc92064938c6ff51b813780fc365c824e168afa129537921ad79db43c71e8e867ee075b2fc70a7214512169672bc07797b61e287fceab1f4c46f98f79a67b3ea876026aa821781f7}
\pessHexLine{19561efa611578cf82173083bf1ad152d5398bc69e37da616bd986d12e9cba61891f8e5b86c7d690c43a030b86db7b3622e71d814142da388e5b03d97ffbb476f052b8b30b6a1b81909d0bd98cd06356b6df51eff8e1b61f3c0e2b6bf168d8eb29ada63a2fea4a4c90b79c184597a6ee744fdf9cb940056f6072b0bb1d34a9f3a6d72b4c7a212ac978a08dcc2d6f242fc06a538773038f95c481dd5364c5a975}
\pessHexLine{718ab54c2ead1379415a659774ba62ed3719db27961189386edef23a6bdede34cf422f9b373dfb4654cdbb12d5a128db2f94479fb03900d655511a9ff57aad13d88a26ba56317dab68e1dcf89ebc6549bac4d7730099f3cc4b7877f868e1dbbcf06669c5048b47e3735087a12efd4126d5bc4a408b17ec6dac5fffe1afaa612e8b2c4539d0b26cf610a43c55ccd12c806f256e1c4c2c663d619dca6f85300ab1}
\pessHexLine{1a6bc16d3e241e3da2f1ce6e303e57c8a5f335212ee12006d8c96e7ff8edfbeb0f1f9cc5fdf770130ab07e2400574f525325b1b81c3c4bd1319e1ab124ef08c68359c4695daefcf07d2e474ee81fd96e95760963bf91f75f63e51bf91b693479b906b05a3e2a07a3018e906189ae7ff81b1f227220c2a95d59d2c925e95cce05f47a85618e08ff98ab30405c535dfa8386d8bffee1eff7693b3dfb39da62394d}
\pessHexLine{63f931eacaa9502f0beb8dee1cc251ff58001764403526e44b0bdc2a583fbdae7a18302c5a6cca69f604ef594d71b36211bd231b4c13add1ffdbdde79b90fe7a03d29f336c3de7534c04e037e1dc89ada9ab5cb6c6b97dc612679aabb29b9e0e469f537ca3fce3b3cfdd59b6c20138b915e1221d77b1bb19efc6ceff3079acaaf6e4dcc1dd2df5e392e40eb12e6c6847ad1cc46e1c347df610008df1481e315f}
\pessHexLine{39c80150c714f903c4683dc74683ca0885fcd9e098ca34e37eee59b4b3670b842c714efeeacc5897a82a991755837d6a2339854d4267bd655fd88c84d98c160ebd2cfcb43227b6f57bcd4c65e7a36efe1a14c06f194731a4a912230a27f0a2434762b0b4680ad9fe60dc8a5c96e85116224bb458ce30efc80a7a0a29b211ba92b2f02d9dcb3d9b55a7b7c9cf3a7b3bc98332bd9256bccd7d1b385e8a3219d92d}
\pessHexLine{b6c36fc23d59b602341ca60e6b57fc506e9674ca7da3d98b04c65b159f21e4ecea468e2fb3b536f0c97212142a8e8df96dc9de4a0c5144a9c21fba7f34e16847ad5336615dc45ea304e753ade6a6cb9689eb736215a7d79b71427a1adb5eb32aaa969a5b7254ca6cd62a485e4318ac4791276ea9fb6e8b07c1e68749e74985cd9bb060a79c432d67b33e8f3aee8de79d668de772f7cae3cf33373738dc3c5b9f}
\pessHexLine{2f3015a3718df6b9f158db0f46d4156b7f6d3ea0260c7c51daa22fed85a82919245d7bf5a14ceb7775d1a7658ab3e37b12d4d60c506cf396ad9f079998c88c745d61f4923d816a63423d29a5b98008777b1ad02b2c96b8fed0bce62b06d3ed6e6fb9bb5296e67c0ab82c312b669bf442f6405c64b869a0d4e09668ef517cc39a89345b9989aac3f0ad090e55269dd418e1188eec854b4c26465e10ee1edad862}
\pessHexLine{5a9b7970ceffedfe4ffffa0bcbbe6b16b517cefba730373c647a8ec5673c2fd9607537319e71323d7d476a73f6f2fdaec27eff27cbbabbcdaf5620d14b7793f2fe47defacdadeafac31f29eddbc7db3ee09e1d49e92df05d1498286b5870c5972e771a4ba0dac12f7f623eba02627fca84e4f83e6546fa591aef9a927e4ae5fa9cd4a9b97752ba4257624a5cb10628a3a7345c8df6288ca8a9d9f2ffd3fdade9}
\pessHexLine{1ec9d78edfb6f23cb57fa0b0bed83fc0b60b11272843feed4b5d40f74ca427768a5cdb6f7694b1cde3a3cbb66b731c120861a3eca5b2d3bb86f4caf4d754f46ff65114dbda371ad2dcc13fdc1db71decccca744aedc48413e43695c959b569e6ad33b4bcb59af1af30d6b555b76e5639e4f83272962a44008854a20b601eb1730706196fbe7fc088100103005681d75d054e90f95f74ddfb8b0862fef90f4a01}
\pessHexLine{ee1a681259ddaebbde2b76bf8541c8bf217b253a920b5bcb1c57e791d3f1b6d1c13f1c963c4d528363b60ddaadef08f02e59b27c0fd1b6cd73adc38a86f93b2a1111ba5ad1ac6ee22ef75091b60ab9da6e4c9c760245c973e93bcf794ebae128da1c2efecdc2549838aa557ac10bd56521dd0a82de572583965cf0e0e10e7b9a702620bd02ef56c039e1d6427bd7e482a826d92a7a969cadeb7e29717a6e4e37}
\pessHexLine{276e494c2333cb7a3d0c78f7fff4f96f504b0304140000000800000021009efa377ef20a0000fd20000027000000486973746f726963616c2f496e74656765724f7264696e6172794f766572686561642e6c65616ec5595b8fdbc6157ed7af98be91a2cc585a074eb6dd004d62630de762ac8d26a8b12646e268c52c39e472a8d525c85b50a4af05fa9c97006dffd6fe927ee7ccf026692f760314062cceedcc}
\pessHexLine{b97ce7369b64455e56e23431555e263399862f74a52e54f93cd149a5becbcbcb4172db9e2fa48e935856eaf56ca1e265aa6edffa4217cbea6e6aaf1798bf9fd2eb4ca6e99932f9b29c29730fb9676b355b5649aeeb7d5fcb6a9126d3f0cfe9859a96327c95a71b9d6709ce3dbbc67f5faab9190c3e7af407f16d19275a961bb102d7225f56268995a8164ac44a1b25a649592d62b9115589d3464017bc9a2969}
\pessHexLine{96a58a459aaf1ea93578348334cf2f974528de2c12239645a14a91aa184c8a799e629fe19309e948802b3d5b84e24525a45dc38fa8e48519d1d7c0905c8f2a652a51946a9eac1516a679b5a00b456755419ea524e11d73ab5c64d25c82ff591e2b130edee0d239dbd9dd2a0ab9b1bccc72502855b52c3544996e7832c5ce52a6989fab52e9991246c992987df4d140cb4c994262f2d5b3d7af6b2bd45afcf65a}
\pessHexLine{950b25e3415e282d6a1355e572862b94e8daf6552a756fe26cd98c4f41224db4fa7c09ed55bbb36f16a58202d2fe2d0d4a097ef5e45f12934c53f55c6649ba115dc8747735a81587c1d7bde6a56ae8bc5265b6ac58f5bb2cb622bf9271ace22f194b2d0a0783a24caec12cac348715b20c347e3c13c7e2cda650c39fc4db2f30f75a654999e80b71762e3c8dc5335f1c9f0c84f03e1e7a3a18fb431d3c196a3f}
\pessHexLine{d043ef08dfe3b14fe360fcb8473e9397ea2b595ea8f7b8a14371fcf8b1bdeddd2418f708a772430ef31e649f5a4a81e5de7b3276e3277e70e43e27bd2b4a801898225a0fbfa5251b78eea6090933c12db89bbee9774cbac2dcc7a4c6deadf0dc37e45b775f99213840fa8e59322bd5d07b3acc025a0cc69ff8c127188c9ffa41161c21e43c1267324e9686ac5e38f88c84499319e88ee0dd7981255d95793a62}
\pessHexLine{8726f1e708798cb37c2ea42872c3b0b64142ac924a23fc882520262b91914f57148232a93742adab520a40b8744182c2d235fca282c7db1877a936ecdb2c3a079b6774c8dc2bbf13bd167cfc18927e0a79794c7099f8831dc40086cfe50c41fc3dece9fc43072d927550834f078d893b60d1414f10dee207a02584dbee91ed87b5a579521034fc1d960dc582f7663945d8ca48350c3c3761e162e78eba7279e3}
\pessHexLine{4f098ac08847602407993c76881d4f1a7532fb47c39e6419398ed57f2d8bc525c44030cf4b950944ef7413d129ad32a52bcbeacdcfff84c42b02f05748ab767c6c557430b9862522b4162be387e313b783031b2277c877f0aab8f9e55f4ce5017426e2e6efbf0933939a38373cdbb7dcca84a9d217c87bacd79b5fff7d9826b04069350c4787d739bd87e1cdafff190c74ae9df3c189acc33791d92ae6edf7e7}
\pessHexLine{64a82f8088774f3ff645d043eef7187761f17d8b9846e5c8ca1151ede8daeab6bd2aa44d101980c02541f7061d74e96be265bac17183fa46bc6d498c3a87469d23230bad51e33023e72ea3d647460e2fa3aebecff745817552151995ce4996978d34e2256cf772387937e52cfd79c2f6ab395dc86b251604ae31b6ed6ffa465661ae5504d2050a9a08ff3cd41f285a507ff94e54c42d0d15bea5cdd9328d70e0}
\pessHexLine{1c618e1cae9ec279fb33afc0dbc2ecf3cff55634cd9788a53f3a63fc243c892f54bfe0e6e66fffa845f2ecfd9cff85acf159fb69239c2c0ab26c6773c4f8c20928511b6c89d954967d7bfe1cb31788ec17253ed41a766221d2fc6212d50a8ef6d9c7c93ce24a0f2c4f452c54e3bb0b8ac0121c4e6930c520c640354863bb3a0c499c2459ea2031253a4e9c2eafdd4335423a9c1f664fb9284b0c36ccb5bc1df7}
\pessHexLine{b38ab48c74a7a677f0e280f9c786852691dc6b4efcb4e198ef30080a2a3e439926a49b2f68feda168a5c94d2c21e10028f7c89d7a73cc4c2772ab95854c47d41533674ce6dad8933366e3d283181980d80b28dda2ce28370eb2d2083a8f20ae14406e33f4ddee91a03564f56e3bd0073a7df2634ecfa8dac570a9bee9d2a2253a819aba75e5fd17aab1aeb165e57eb60b7a76cbf3e3a43627281a1e3d825d111}
\pessHexLine{0fd061adf9c8a58b9670e578622f722c49b1289cfd4f69b971f1a0532e6b8efbaeccc0f7830b8dfae6dcb54387224b07507dfdeca2eb6eed35c0fb40e831324ead9708563e1a16523e7e8477cf3801f0c5ca27d3b55171f74cad041b1a214e9b4fb4380507958b9a91baa2a2682135747f3a8c9ae2fdf652cd1f46489fde6910e1ab09ab0d0b001064436ef143b3c9321b3a384d7e8847790b3a733481c67844}
\pessHexLine{c9adb6e76eb0613f210333d25066253ace5751cec8d3c853bedbc80e334741948893cf8457842b67f6e4f8e6e7dfea5d57b4ab08a950bf72536b2e25bfcee325fcfa5bb8091af0f46b34fe866a9dd8e0ccca6dddf2696e44e9d8d5c1f8066c14b2b4ddf36d3cbb10f74ac216eee6d0628a9af7ab832b5f5977bc22a084647b705b1847a957e56e1d6c6db13be9d7b9ebba0eec83b839c3f426c36e290951835e}
\pessHexLine{6db91d70ff45ef21a90492daa71b978d049a2628a1a2368b9f4716140762d8075a322ba5e8716795db4f3360cfe28d8674673b864a9559a25150273301695358525b98d446e2fa973abbb054669956dc7b35d51695ad916527aaefbfaf5e272373cc9ea6f9ec92ab68a717ab665b3e60b22244262053da1e34f10fd7e04d3a20ca97b75176d7b2f37897e495d8880afd72c4854d1599e56ce60a1b2abced0994}
\pessHexLine{913f740fd90eb2cfe20f214ae3964d3bb4698648a4cca0476a08d1d49c71c4b0c4c24c1662dec6913938e4e46742b3cc9a04a7f999efd82efff28ba3c8043395452012e5f3089fee169a6c6e4afc26d4f02215a42997b2b84278e9f1496a281fc1cc6b441ff835e963abca1c7bc49a96c808968936e17360faf0847f77786220d8d0c7decd0e6d2ddfed346e2b0b48eb0bc381642f2c1c0e79d8fdff0d710f6a}
\pessHexLine{c1f36925a15b80365d8fd2ab5184062906566fbd18cbcb998a9d874236cb72919ba44aa840e2e11cd7344dd01a8668c217ab9cf59aae5d462c68a9c7cb361b6da78e0b2b541427e8dc0d3fe050a4858ca09b5e09f0d382bd8e86b823a3a7a06dd65d033801d5ada2a29cd4401ba63597ebade592104c2cf2766b7ed7756e479695f3e6c8b439c274f95cad60cec134cb6e41abebadcbf3f656b2c6f3f6f1a8ff}
\pessHexLine{78d1946e1c9176839e072931b1eae934c3fcd4ceee3154e35fec8639daf0fc00e6a948d1b652b40f15755be72aad83456ab43bbf5b0bb97dc47d046edbce2e72ff6865eab7f5e33adb830edb04e4ac268101ee9a3b4d53864e29cfd445a7fe5dd319ab4ae00644d78dd9ab6dbbb6055e3a88b8bd09e084d0a91728aa757c9ef7383fa1caf777281758747e1a6b229210e54abc3d4c7bd49bb6ac447961ce9b73}
\pessHexLine{48b32b71c7f527add6e7658ea07e7b14aa1b8e2be61865a6bd856d506be3af7567532072da270ffb64711821b0039269d354adb955ef76da1170b06eb2d9f6e03a3bff5e83f3d0b7c6dd67c607b5347b352400d17427bf5bd5f87bd68d4dfb5383aaeb4aa7b52bd5c273eb12d3ee7b9a9adbbba19db1a3e81d7ace9ac073a93dda1eee8ffa510b727bbb91cc0f76674ed02a1d0d9ffb3bd3204b1da2ed8ff2fa}
\pessHexLine{2fa21ff2e840fd4f32179d5284ea63cdaaa5f9b626e1f9dd8a44a8d4a8fad1828a2c1a7a7b7fabb61534d5834df1c4214afd0f2f258dd8cc0cbf50edbdd40ec52de5118594e6c997fc7fa9e7791a3744e93db34813ea92355c94643df9cc96646eba5e305423b936b65b10b6455b9d45ef4c422e9c308ec290338abba125df7d6022f2f71246a6b199c5df97c3d13c6cabfacda543e1a0e3447e3fd33e849381}
\pessHexLine{02fb77fe2dfabf504b03041400000008000000210039fd21e6ee0700002f15000024000000486973746f726963616c2f496e74656765724f726967696e616c436f7374732e6c65616eb5584f6fdbc815bff353bc9e4ada5a26d17653408916b09316d974b3ebc629d6a86113237224b21eced033434bde6d811e16457a2dd05ef7b287f6d85b3f453f843f49df9b1952a2653b4ad10ab645ce9ff7e7f7febbaa}
\pessHexLine{1ba52dbcaa8c55baca9948bf90962fb87ec39969352f5eab4adaa8baefd8db56bee546b53ae7e66b5d2d2ac944143dfae4277000bfa3aba05b096a0eb6e460970a942ef08cbe86a2ca6da5dc23130ba46acbda8c6089dfc0605ead7811354a5c4b55574c80bae2bae4ac00251d2d159841259bd682e07261cb14dee156ae5a690d6ee4a22d38cc592590561d1402cd73225671034c16c85c005ff1bcb5b85770}
\pessHexLine{693808a52edac63cb25cd78e87c99934297cf22892ace6a6613987a35f1c1f7728749abf50c69a48355cc24ba274588587834ec32fd912ee42f8f6e2715ef2a2151ceec0d933081baf101351497ed8160b6e6fafbe2b3537a51245b7715ca3be4782c9c10252efdfad6e738b22782e6ebb17e6d72d93b6ad7f23abb9d2f5b11288a303e2482b354f5fae4d7ad45b2e8aa492b9aad14a6c86340c77873cf91782}
\pessHexLine{1943fe14196e33d5d00ed46cf596e72f79839ef0e9678f1fdfda43ddb49d718626fef963fa4451a3ab2b66399a6f4ef6544b26d142b18409dc7cffd704265378fab3bd381eefdd03733a67397a36c8fd274ff762fc9be0cfdef87ce6503dac90974c22228fc4d7ba79faa72767c401a99fec8f933de2f44146278ed18967e408234433b458710ff521df7defa99b285f315d398051edcb4ef1d3aff86fb95670}
\pessHexLine{7906b1008dcb5f6208bbbd8d0b73d26f0297cfc7e7b1d8dfd749eac329c14b9c401cacdefcf947b979db34a2b27848847d9802460dde09effb7a4d6ebc37407440863c8d7891105b5793f3313c87f1674fd12812f11d5ae67cbc4989821cf57fffc7d5cdfbf724f968f5fc32197a8909f6f0c117977443b3a26acd5a0f54b47f4948b299d904106efef49708f01368bc020197a8e32064524a7f84fc25ca35a4}
\pessHexLine{9f00729d9984e886a5bdb5f322c400bf87d333987e0eb16391aa99e1fa8a4396a44bce2ed034f157cca6dfa2853341cbeeca6c324141f1d6ecda8927302d1c900b315d7b51bd3c12662481333e99d9dbd19b0121ecef1ed2dd215e4e707780afd09f213e483127cb970a0ed7a2cdaec160dd401f44194d9be759dd8a51afe18896595164e8f8f5d986799092d2bc869c350d5af2bb1a421cffa173c7dab9204c}
\pessHexLine{9c04f1a2e5c6f4298a5c43a8fc022fd5497207aedeac9bd194f22b0c29792bdc496b8760c910f292ecbf0327477dbc27f7c7fd7df0302829aee174406244be142e66356b06ef9ac9850749a8c538c3da99356a79e6083a916658e60a977830dcd0fef833b7506f07596a9196b3b1bbdcca39150427fb3350355f305c47b0513ee74f682622475f58d74a0b19948148c62f3b441a4e317f078ee052a1dc39150e}
\pessHexLine{72eedda80dd88c1ea637222932742cff403ee71ed41c75f38f92d917cc841725b97f38f15f08b2433dc713595510e07a09a70d3f7bd641d77bd3336079a6e7987d4369f88874b2993ade285480e94384382fb14548bfa9ac44470989377167e18e73c8f2a1ecb2e1a2c3c4de53dc2110d636e9b3c13d643bd7d0d8e44c3add5c3aec1aa4f41d5b509adc16b7976878fe03e9f330f948157af7df62e37d8e72a0}
\pessHexLine{7b927c65e15b4aa321c5ed9e82c3e5e9e7412582edf57612a5324daadd97809d018729e7b0432957125b2f922a6db0e784f86bd71ea5984410c1b64e2ba921fef73f2753ecd56c829f5edc9056916102ada9e4029eac892e343c791672c1713ba36d941e097351d55197eed1be81ed9c9a7b0269cb3351647410ef1e643d95627783d5062fac5c49bb65006e5a61ef35f52a71aa6d71a9b95ef02356518c445d}
\pessHexLine{e13039f696f0ddba6a307cfa25b624924ab6afdd71d9e0a25516bd85ed3fc1ce47d222ddf974eccb4b5c52b9776202eb02966cd9902d6b4413e71424132f5131b5ccd405bd4b284dd21f5d193a1bc4ee947dc3cc85499738091968d20b7e9d5e7a242b074c83a6a2b48b13cce4e6fb1f43646028afba36e143cdd020607792d6872d2fee9516f7da9c1759a3398e660f8a1b744207a96c4585c2bd9297471bcd}
\pessHexLine{4881a5ce77e9219dff0a0f7594bab5231cc0706c70ae6d70004501d112722d31931768a3035499b26b7c0b8a0999da09753e26a8886f69bacb423964b0ca192ee699b059f78ccd688989357eecee22e5f17993d6082904a52a7b4d6ab61849ba23376386fbf615cfee6ca1105259adb0116214529e753cf6726fd37a404792500a1aaf6988ee4ae788503a4bfae84545d59c0a3cfdb53e7f61d1a315ff35df5e}
\pessHexLine{f47d00b57405cfab8227e42c2996eb71e214f705b09fc9ff8bd81bd4c360fe6f943654a939cea729453965f23b37a94c907bef560eb6c7a75d2a9f4be19d8a5e501f51bb14a0bec37a8d4f78156732177c1f13a4743043e4c24cd7a50ebc79f3c3df8741974afed39b1ffe11fd6fb310d112440a33912561e3ae0d58a7a6704c87638556cd3dc77c10d24c4a4562ea85741d30d1cea84cc9227304d214cfab99}
\pessHexLine{65e848a86b2946944e46d908bd10d5fcbf672d272ab6941b536e3f9a4e7ba5bcb7b8be9585e8db6ce8bd4267a1e8ba627ba017b07104d1e898dd1eaaa7bb8ed41b9985da5614fa6c6350db9487500ea3819b20f86588fdcd71224d93de5661429f8602eb3cb573e2908eefe87b317d8a2140dd4035ed0a7de646998d7a9f3e590f26216975bdb5ec9d957a8518fde7e66fff723d54d2bf9522e8d5a4aecdf160}
\pessHexLine{c66440da767aac4fa39324247414a179e8f7817fedfd07504b0304140000000800000021007f7c1a111f090000211b000025000000486973746f726963616c2f496e74656765724f726967696e616c4d656d6f72792e6c65616ec5595f6fdcb8117fdf4f317daae4dde86c5f8a024e5de09c4b70459c8be14d0ba386237025ee2e61899449caeb4dd1b743d13eb640fb7a2ff7d07e837e1e7f92ce909456da3f}
\pessHexLine{8e1da4ad834012391ccedfdf0cb9a2ac94b6f09d30566991b122f98db47cc6f598dbba7acb4ba59703b18be8bd28b9aa6d201b7cf5ec67f05b29a64a979015cc18a2859c59069a1bae6f99154a02ce839d73405e33219142786ef8ac6a9b0cdee39cc9e63caf0b0ed99ce91937c06fb984493d9d726d404d612aa4304803cc5a5e56d68011655d58265122532c476014ed32a838bb8689aa650eb94246525940}
\pessHexLine{d1ea9243ce5951a8cc4b35e176c1710fcdad16dc24f0ecab8164253715cb389cbd1a8f1badcfe6ccf0a0b3aa7049183fafe53937aad6196e13c6bee32c2f84e427753ee3767df4fd1ced325745de4c8c4b94e8ac60b237808c7b1b8dadae335b6bde0cbcd3391a522fdfdd723d47de70a68aa554a560855f68327ce4702266ef2aae19bad10ca492992ad1e26c8276363c233378f2978df30686db5455ce4025}
\pessHexLine{bb3be7d9b7bcb273f8e5fefefeda1ceaa4ed8433f4c4c12ff6f7d708f85da5249756386327b655fc60fff0f960c02613cd6fe11bb97ccb9941cdf253358348c211dcfff0f7188e8e21ba693eeefff4378816180506474e312857c3e7a83cad9470038e6230c8f914702b6d7f278c204dff10b8fe1122866faf8544725aecb844f30a07adb218976c78f0abc30f92b61f00dcfff9af20c282e8d633fb964bc3df}
\pessHexLine{f0a50106f32a4e0a2e67763e82e77b6ecb97bc2830e220da454f3121e2c1a0d202938353c02acd4b2f701a16a53e7a3f476e141bfadad3be70ff979fd0b8c383782f0a92be6619060544e8c8530c0019c77b871f262e684f84251dd0059325f25313cb70ebfb1fff29eb72948bf2fec77fd164232c8ea092e864af23ae2850c91322d9be53a01813457f4f9c99b35b0e18b2103dcef4a8f3138def8cf17c2f3a}
\pessHexLine{d91b0747037ccf6c826092a23afe31b5f01c22ef958cf8069f4848f15f843ad3836291b8a625a76f11c7c9c143938771a3a121e5513bcc9804a18936c607ee78741c466b296ed1cbd35a6210a670fc6b6715411c10f82a50b258c2658745861eb0a33090319da7c48206ecb2e27e044174240da9c86f48d32b445330c892dfa197c0245633f46314ad1904817b6e510a8c80d8d3200388264bc83bc28c472757}
\pessHexLine{2f400b398be3908784662701c43f239ea339adf9fa105de6be08001c42028b9de3a20293ff681d479a0ca630abc8d225bb0e99102d84ccd52255d7f42d616e9a784c91cff7fcf75c2ba8926bbe4c6e682586bdffaa941156dcf244f29f6306844577ce916f15962e86a8ecebdb5b66ae4db2503a372dabe048746354250b4ef634208eee7ff8296e042888d51dfa80848d2658a8aed1403810223d90e940966b}
\pessHexLine{553d4036cf511fcd72511b28c21c9ab179f5e9ed8371e1e0d6d3fa385f2dc1887e01aae433867cd7120d951f4219ec3e2e94838d46e1020545199c833a63dbb08f1c9a8652fff9d8d78b151f1cbd787920563c6a7663d5c58a0b0fa0550e3f7721e7f0ebc3bd50971bc6af99d049a6845cd5e584dfa2b472e8f6c2bfb22575ece44efc7d5210bb980de6de8ceb2f12d1ffe35876115a202114c3a13ef6e2396c}
\pessHexLine{25de29abb07fc953c72049a057af90c9682aec281da19d43d5daaa184ed719cfd34af3a9b87b503fe8db2e7ce22ea691758edba2b4ad12148fb4337e0578ad68a6ad041573d351af016cdacaa462798e92758a2cb53a6805b70dee8bfd6b8e95a561979595df9cca890bdb33c7c1d5c2c08d96dfc48ec2a380c3f0cb4dc2ab56c8ac2de76be51059ad3201336ea5e5aa3a5c7a82ab002471c84e57648cf8c85d}
\pessHexLine{f5c327091fca8b334beb7e1486fc1f0c3ad4e1e5b8b571470f168a910b113f1b82e40a6a83b509b050cef4377a061d128cb095430ab4ea6abbe3929a908dcd51d9c3bd6ec2c66dc602e8055ca2d0a8b12fac5d61286c1b13216baac4aedf701f05f71f4912b7da3f01c93f3e16c97d562987fc0d12a58620bcf56c0be16b111f6132deffe3df147b71fb417e8fbde9bc73c96534d11e587cbebd54c6626cd2e9}
\pessHexLine{a483b12b3e14cc1ea843b5003a10ca19dfac3dc3f5cad3af397ebd4b8114b9c8820e4c02cde5c3c3642354ffcab729cdc1d433ff9cdaa36b6902eda1a31d87f36cfe9e553c34a08fe85810812aad30f1295283aec38d7e7e9853927abd9d1569fba1f587f3d5b0af35620a9dca485557bab14e6df4830f15405e180efbe1117a3b2c5b6cc65715ce5bedf2e26aa72a17d82f44170f1c432ee2b8a35b98bc18fa}
\pessHexLine{3541bf76d49b7317a3c755e5e15a19bec0fea4ed4bbc82a92bdc9da3a9ef16d6b50ff51d8eb7fbf053a7af4db59b357db5db06e20bb5231b6d488b629dc67e43d9d1a68ea38e34232fcc685d273f70ca96ad3e23a7cde2549458a7ad7f5cfb07eec05943161472c589b439af653211f6d51d0a62a82e8efa8a50726feeb36696264793a9a7e959bab7a5bb1c6bc8c87229e29b7fc1e3917fa9d4c2bf5cf8879a}
\pessHexLine{627df3af92d997cc840f25f9882a5f8623a9c01adb065c0343bd12fb7434f279f12844fa544fdc07c6166ada9e786716ecc103ddecf6933fcdbca199ff4e6037456fc210c28eb626a95369dbc4deb853dbbb4d46734c469f36ddc5b6ab84681bd3d8dd2f2ce000771dc354abd2ad4556b416a3c95f355017c53391f3554310ae37562d59ffde28dcc23852977044e85e7a15bef566436b4576cdadebaf4326a4}
\pessHexLine{be3aacd8b98e01a22f5f527ca17ed33774db4d487e67692576e4abc1ce9f9f37341f2e32b61c29fbdb6f65d1ae27477cc413137ac2750f9f9aafe594ee367be9f2c27581dd223242d07078b1e379d55ec4107f1a449f5223153df1dbc578088ad8bb3e6edc1b9313e9eafe19bcbae57a09742fcd34d0e18e1a6dc253ba6fa70bfbee0d7bff469f92960daa55ed977539e19a16ae7e084080362310322bea9c52}
\pessHexLine{83bbfda698b3cf700a98d66ce9aedd1b00ac14fd32a0d385c8b151fbff209fe75159dd5c3f3e808131dd3e226982ce7527190ce25d9038c462de43c13397bf3ba85bb472a18b845b6b434f9866c935cad485d6e6fc894012c27435bb762040555eb26aa5934bcac30fd1d970e37483f844a176e5067cd0d222614ee9a0d31e0149cce6a38f8c2ec60b9bda8522b04b0d2fa6b8d293d18007c170f5d88141b88e}
\pessHexLine{1d14fa4d370f915e89ce35654b5151e0e34190feeffc81e73f504b030414000000080000002100ea404a2e2e0b00004d1e000022000000486973746f726963616c2f496e746567657250686173654d656d6f72792e6c65616ebd595b6f1bc7157ed7af98beed92eb8dc53880a0c60524258603d88960090d50835e2c7787dab1f69699a548c62d90c4aea13eb6409ff352a0ed2fe87b7f8a7e49bf7366f6428a}
\pessHexLine{f225018a382267e69c33e77e19aaa2ae74231e2bd3545a25711e7e5536f242ea678bf29934d54227d29c25994c17b9dcdbfbe4de6fc499fa5e1a51cd45934951c48dd42aceb1978a248f8d2122a28967b9340181282d926a01a21aebb84c194dc7cb3dfa9ecaa44a81d9c4b534a1782ce354e86a6944aca5434b852a459ca6aa5155299a4ac82ba9d7c22ce673b522e070ef696c2e8506299d1a8be52eaee375}
\pessHexLine{5e81e44c352069c452e6397ddad30c1ce474edbd4ff6cab890a68e13294ebf3c3b6b95709ac5463e9545a5d77b552d4bb14339ed1ef19eab521e2fd20bd96cef9e675a9aaccad3f6e00b591a093a96ee49a5c13f49789480a6196c3c8bcb4b71aaaeaaa63b8280aabc385a3415d45f95ddce9725b489cf6ee30b7501c9db2bec5ecbb8c017952ee4a3b850f95a9cc202fa58e9264be3f52d99e2062ee0089904}
\pessHexLine{1fa9385617df00050c68438e714f9cc3b019306066a8b93790b37b554a61e22ba06a39975a96e0615e6921e3241b9a93cc91cab948eb6fd9a0af6a71286edefcfd4fe2f9d7f20f5257a29e0a0f0787e209dc5678f6ef694ed6ab7ddf17870ff784c86104b82116c263974a8d1feee3009be17e68e0b1622c3c5a4dc222aec57c510a2d1efe4e683ef443b32800610172595e34d9de1e3ca7d2b20073511eafab}
\pessHexLine{45f34bd80313a2130fffc0213cf4095f81f578df1f799351ed8f87bbe2e6fa9f8c7873fd03e9e9e6fa7a2057b82f0e0f87828693802115f8788408628201213e57532bfdcd5ffe2136ef2565cdd6b825839d842c1bade0e0d84caaa256b94ca376cf433c17aa44a87bf5e143880511aad559236bbebf255142853d7ac4ecbd1fd5a8a286bbc02b9fb7279135c054c44dc717880338a94ad3e845023fc4eabfff}
\pessHexLine{19623b1d07ec846d009c54a6095b8e60c17ad104bf9784cf6a091cf900e4a796a2c24e45aa1399168a8d30b8e47dc499e74c331a2b2523952044581dd10c989402dfa396cdebf572b76a323e95ab3869daac1bb1ade1bab55657c8d6a27561da8f8a05ee5b89b5f561f82656a3b5df3bc88abf8ed776a7f58fb8ae21fad771c3dbe0202c6a9290f8aaab65847c4dba4329489823d0646a9317961e962045f860}
\pessHexLine{00e8c447a4d545d6884878b49f37cc7864643e172b1f01c88422f139fe1fe2368c5bcda3ba2255cc9b1df86b52e65a000255e44a356bbf8f64b08ad40c3b508d7805ffacbad0e5a8f64eb03c8d350a04d530c110a0f7d205d649e828505d6c83fb65788552da2971323a0997569127e179fb251d57c62596f1fec1966ebd8172ad095f86ca3c8160c84c8d8e4bd3c65876f3d38f84dcd9f3c1fdfbf7c1d67200}
\pessHexLine{f0d306c0c1d6e9eb8d536ff202bcf9f4d9f1e70fa0df6c421f906cbec31add81f3e70d9c93308f6732472943a8b4756e28cfdbcd2b5af8d106bc0ff4737232d4f10b293c8fe466664696a9d10e9e7c1c9c0fdc3bfa680243640e3948f7abb97084de6e26bfdeeb9c0282c1ce4013c1a03d18ec9fc475c0ded8b91242334017b214cce521453c1f3cdc9fc0f7a81b53a974100783e307fde9d4b1faa3752bf61e}
\pessHexLine{760ab6b293a12ae445bc512c67154a8c57b669c6db8e336cd5ed615b47bda242d7b930e2f91485737a7b1f44b0cf227a4bd5648ae82f5b2dbbc89b713f764cd15dd22d5a15c863a276c71d789864556560c19dfd5ca8e354f1959d0db7eab89772b345cc325fe3ed032b72edd3c58c09ae1f8cbc659f03fc71bf78402d40bf1c640a7f0bc7d112bbe1e16b9317431d74798672b5d7f731119a86e0f69a787715}
\pessHexLine{a697edf6492b5cb83fddf46132b063252a551eb479fb7b5832a03f6dada07e8d2b632784dbcc6973321ac8e40ecef86043b82e87d40313331cdbdd264e9b5b078587ab06ea8eb2968f3267faa8eed37e4922de17d6cd7c7484fb7d7e2347dec75d676d6142ab4bb4116e201b71edb1d1e36f27ed5d9cc0901e59d68718db39fc2ef89cfd6207d6ebbbb032f0bd9dd577c1e516aecd6f99eb4ebd7df493fe381b}
\pessHexLine{7bee6e6cd943daced9cbd9bfd947d99f7b1e713e3a03d1125a8e3554ea9c85b41290a8f4e735fd7933ed670b93574d3778a2c359b483a6a8662f91f2305734317200e71aeae1846d0c179a46d10243e25eac75bcc622a7b443438942efb51209e6c2763a5d62c25cc14fc492a3b79b50380333485d91a3e86e50b1d7caf49c79c13c50b41381977509afc13706409488c2cd281ef20a7ac0b0a9384cba29047e}
\pessHexLine{833984467299da2492f16834194f782ce953ebc6ddb6977c6f9ad562d90170a0dcffbcf6398b7c64e615af9a4e529ae05d47849bdefe8dbf39b21f9a9c6d42dd9908ecf653da3e182d91d20ef6ef5b5f7a31b11df18611b22e8d0f47f570b65098c05dae821ede9deb331f8a22b986291b92c2d1c11acc601b393b36c0c53ff3474fc794a80e7c7c347726deb44b8fef4a7bbbb3db3bb5c0b17cccbd936c1675}
\pessHexLine{641dc8a62e6b76989b0d650df26b129849de918e1adf268de19434b44f70a77182238a501710e8ea1f95411b1a8315746f576c94478b92fb1d9ebb226e9f03781f74c080a82f510a2cad66c36d9e1bdb8d24d669b428d5156d34eb5ada9db9725718924e7e47424e07c9f0e6faaf42055b818a1643a270c867501e140f2fa3d4638e1a6b06afa6660dbdd9c049eff63fdf4596a2c61389b3194d6ef5adff772e}
\pessHexLine{ba70f8905040f945c778dcf31bd9d2f0e161b4ab521c072699de9e6929af47a6a0f7a757479471614a24a75597038f20ca1c8b23a4289b01672e17da4c555dd2f2fa07b1bab9be5e9900b327b89dd9c1d8d80c6d5f8678386e637634eba21b1565c1ee88538e33ecfd51a0f5e1948e80e035799f581188ca7030781c581125b0b1e2a82304bf3f450c713b04248f2ac55a646ba20bf875078f3aba9efa7ef750}
\pessHexLine{306cc1e85eeec1282a28ca9d47b78f065e7b8688c607b14377ba911321d04320da0a1186be2dd0a7eea9950aa47b58a5526d1f6bdbe017094e544a168b135d197e89e5926bcbf9dec67b70206612e517e55da764fd35bf23c10b0c946b2a4def2d5c84b78b6144ae1ed9fafd1113fd655715a9929d84f33c6e4ef3b80cedebf85a5c0e4bd48a1fc61cc3e7c42f0daa1d8e3d10929fe6e8efc4c787ad55ad27b1}
\pessHexLine{095764bf55dbb74ffcdebb90482f379afd7e0898f87757935fcc187b182e20f44e95f08354c7cb8fa221bfa3d6cc83270b7a9aa73683bedb90a250eac56541774ad809887172c67dddcdcfff8a8328c85473f3f3bfe9d8560659204fe7b0e4d3b80ea18a6cb585b40eb275a0e7b9c3faa6e66241150519dd60568dd47cce98aad9427d123c7358274e6820508f15f17fd9ba7f0c7cbef19e0eb6f4850c804fd1}
\pessHexLine{e5626b909d602422c09af2ef184bdaf73068c405d95765bdb07d6b23e9871b8e892ea4ea58d16f2c1424f4d0453fcee84b6cc06c17f4c18f8b06f07beec50a9ec1fd2c8fc4f6b13284c580641fec79c7d00dfca29f54724541442d5ea68ce06eb3eb828d42acbb89b76b7bb9cbfd74e49dd2158f63939d1154d8f14ce5a5ed08ed20db83f2532a89f02d92282da854bd8b10bd7a3bef61529fd2d30b8f1b5b44}
\pessHexLine{2dab1dd51eafefab198452c865647f161ac83414b56d64df7743efce14a2dc3bbd43140756980db85d0a491ce89c7fe7d8044d7219eb0eb6308855cf3d7453f3c4a346d9fd3cc09aa25c641b3dec40b292de31b9e8bb7b4c729b2572a9ee9ab9fdc12384b73db3ed89a5dc358eec94b895f8190e0349bbe8e3dea6b6e78599fe960bd96d4db4eff7c31287c006bc7d451deedb2411f143327342af1c3066b2c9}
\pessHexLine{07b37b9b09b41bbb9820d9ef62625856773242d5b32fac9b20567b7dd7f4e9a855d078a0b971efe35b72f0e5f0cb4dbcc9f8fd3e12c15b89daa427eef76f7a1289e1ae9f48ff07504b030414000000080000002100f95a8a9e85030000cf08000021000000486973746f726963616c2f496e74656765725072696d6552616e6b732e6c65616eb555cd4edc3010bee729a6b78405f353a9075a842a040209b508}
\pessHexLine{907a405bcb24935d0b274e6d2fcb72ae2ab5f7aa2fd077e04edf8427e9d8c92659feaa56ea65e3cdcc7c33f3cd378e2c2a6d1cec4bebb491a950eca0743842b327a439327a644411c9074e3bba4c0d3a3c32b2403b7738da3d3961e1d5beb0e31d6d5d14adaebc80d3318236191a905617da5463690b9858cc40962020a75c50f938c88c989217bdb4b21c298454096b7dce48182366605064901b5d802354e9}
\pessHexLine{cb10de15145547203a9ba4847b3e0bf6544fa89d8cc0f01219acac46a5a0822b91625d6dd36d28fa58941736d21596d03671e20361a127b8d77c94614e89b11206213e864db8fbfc3da1c7db5030fd815f3fc263732b0250e8e09a8e754d1fa4ab418f9995d748f6f89aad33a743f0f235db18f8ff0acb911b0fd69328229e2e8543df9e365880b02996996720bee872c7013dab4b848b849dd080303b3cf599}
\pessHexLine{cf67944754959ac121b1c68e88ffa9b4c86ce344e649996bd510d7c0d05b3385b310523521bc10d5900c7825520771b0cd51782e4be27484c0933680e5523952028fa27907b2e4b53afae4c595d60a8e938006f1ed0ddc7dfd09b737096c91ad619bcc9e2b9fb5edcb9768c77afaa8d7d6022d35e75e2b96140c674dc07270e27ae2aa891b0e5bae164a0a0dfa03c34f5ce7bcc082cb3c87b89b074f285496ce}
\pessHexLine{68b8a2539d63513c8cc2967d68bfae61474d507b474b2ce9b4473bd396920a93115d040f8b0d9f497629d4709be8a29d2361c66d4c20fbc0eaf7b98732b9029978e7a4e590d62d0d90dcb3fde428923649080cd4cf87397c1d1a6e5178cf87d25a742cd5c8176ae181e7e5c61c4cbbc579cf44a0b5d082ce46e8761516db9c26d09cfbb2228c49754f531d411b5bf1630b4886c102b983f5969530405d92121e}
\pessHexLine{578a175faeee15c0cfe90aca9e2e2370b9b1b654a75fdaf8581f06af96e2f6bc9ef4aa08faf6c83edf58d0ed94f6d7c5d74c905d6c1bd878d395a928a0f687bb6f5fa0e1db8455ed67ed85b64286f1d57c084d9c976f886545453bfc4e38a61cb79334f57ba182f41eaa9e725f914c098e7e932424f1040bfa2ef8e5996b84da210cee9fa1f479d3d3f60ae5536d2ebafb93c43e12dd10a6345f924ff0fcd314}
\pessHexLine{969e92c433e4ff1b9dff9dccc78551b7794f1a7f457baeb43604fb72419e01f739f2421fc845e65173078ccd012b6d096e0dde10559b7e340d6a531b99a59397d2cdbad1d2f5fad4c7fb37504b03041400000008000000210044cfc212be0a0000af22000021000000486973746f726963616c2f496e74656765725175616e74756d52756e2e6c65616ebd5a5f6f1cb7117fbf4fc13e654f3aadad735a044a94}
\pessHexLine{42965d28809da8960b1b15e4056f9777bbd12eb9e2eede49720df42128d2d702ed5b9197006d81beb7cff928fa249d1992fbe76e4f3a29496d4b77bb24879cdfccfc861c3ac972a54b769414a5d249c853ff0b598a99d0bfadb82cabec248c4554a56290acebf846e9a23ce485785549d7eb252fe33499f807e94c4c34f78f557a255596c0a8e773f8f54c4c8bc1e0d1ce2fd8eb5830c9cb642e76c45cc892e5}
\pessHexLine{5a7d2dc2325192a9292ba119a69b2592a72c31133271990b9d64d0db6707693a08535e14b824a6a081e3d86204bdc3b48a12392321e542b148c84230588f04a5a007d720bc2a8b2482f6382906a1aa600aedd3aab4282b2d45c452be607ca6852860661e96e9155b24654c6217b14a052b543a17faa302bbfa6ce7d140f24c14390f053b7e7e72b20429e2040b95ece86aa293e8f9a5082bd2b71f79f7fa48f0}
\pessHexLine{284da4785a4533512ebf7d1d6b51c0622223dab69e643c4d61befab9d455086a894e87e3944bf60cc1799ad82f603880bd8cb3177c612452cf7a4d2f157c70fd94b0843eec3899abf2200c4551b0631e45222239a4ffb1566aea3f4bc8aa5c5f19814d4bcba7acdc435594cce2f03b994c95ce4e08e3c1402a19aa2caf4a3e41e48dab188987ce0f06033e99683167257809f324db6337dffc75c8f6f69937de}
\pessHexLine{9a10804f93b260727b3cdcf2767ff5e4938fb7c6efda0d5b5f92539ef02c4f05adc74f24ccda7832f3e8c509cc072e3c1cba392738be336747d409bac51db206835c27735ea25b0aa545c6348f92aa08a0d58b6bc9f62d8bd9cd9fbf87df30d5e48ac57c2e48533b66024e1d41a7a1bffb29539998f1467c24a62064f1422d70c5174ef2e997e2f7422b7671c6bc946978fd024ce4666d1cd6fb2a379fe41c5f}
\pessHexLine{d938f55ff3194b419a5d014bfd54c859190f8708c780b18c9761cc261cfc2e14d16b01b2d3d5de1465d0fb0f105f60c680ed7fceea503f2945cebc1c5c19bdcfa31ede499501b2200a661ad248f01681e3bcc2792eead3b3b41a2ee812c0d3ac024faedddd03e7485578ce40d7747b5b0f1b8dfc8ce7b9886036fc6311c197ccac46f75a731100f180c537879d26f0acb17010f418fa56ca3eeb5a4043c86fa8}
\pessHexLine{e83acd8c37c1ac21503bfad8de7d0d768dc01790119892c099a766eda395958ee251c7aca3dac17c5eaacc2275d6b1e766621b41c64856d4c839432dbad74214389b1ac898078080971d20213425c01ca3908bcfc6ef9651a6814fcd544bd6651ef1170e2752918d512a3905aeb7b10bcf459e26257c4a7159223e94a89a68b1ba04f8b7e94553135d588e00e99dc4210a5569a074ffc2507110f21cb80d324d}
\pessHexLine{1255e28d48663172ddc5defec5d06a3d6488417cd1c8163c34d44473f8e3a6e5085fd7b6304bdccc6b831a11177753f0f8098b272c57050270f3dd3f3d9ad9bd04fa1b2dbf19f7be1bdf7cf7af61b34ad0196dba946f2d9bfb854d10d0e90e5cd646dadecd377f1f22855b5d98b37b2b8500afa3cb73ebf3d83e82b4e24370964156a5cd430eb1503fa8297c3d635581db206b805d9a468b296861de05c856e8}
\pessHexLine{1b001ae21813631ef90ba5cf316f9490e50bc46174e4d3ae063e35e0500050dd5c92fed844f22629256e212c68365facd09e096763754579211680ac1985fea3fc4902de84eddc79fa5296026b5569b9d6e138cdc232a167e29827b098aeaa5fab0437871b6b4b7aa46d252082e119652c65b5cede8cf65244e838d0e1b2ca58663d0f4c2b5699d5b4d2590afacca56ffabeb20b22815d52b2c2522226bd60a7}
\pessHexLine{0d0d3b951d11af23e826416e9a1af4345dc5045c3c29e2a01601a1f3fe00f47f7d958b0fecf43770a0806fec008011bdfe7880718be14f9b8ce625a1f6be02da208c3f985d996171c1e0fdb07ef4c45a43e7209d64a06f9848345d41c64a57e6557bfb157cccf7f61fdb8cb0b70f13c5adbe96447310fab8c74740f4fdb2dafa8c66fc666d5673caa7f74a67c665c013c0503533c11b93cd9a9cec1ccfa69a75}
\pessHexLine{b1f0ff557529867ab505513d3eb984d2dde14f237ab15822a99c4216fd9abd972c73407ce800c1e125840234dffce92f168b5adbcc2e3b8523e725ed10ec11cdf1e84b5e9c17982a60ff70611839a1fcc1590299ed7b0a161c1d67742a39e67046b7327cb33e7744f1cca27c4ce19038411b4a566d64bdcbc22ff939c487cba5f0c2edc5a935d22aef6dedecd4dbfb745c72454bee550df288b83c310a602262}
\pessHexLine{156e2536ee3aee236babb7a5d91f611aa34ccbcc9edcdb0757e384de6d346ec6381ac7fecbd1d8927aebf8ba567008e7725524046c5e15f10afd7749be93b1ced68264dcfce118797186719d998d7867bfbd06b75b884a4d4a0e73c146294ee180118c02d803ad8d0a0d3b5b382f05669edee05875fa3e03f4b2a279d3e1bacf3efd9c204756a3380910711881518169f287ff58328d53bbad03743aef070324}
\pessHexLine{8e022d8da0bbfce650966d94313396aae429e3dbbb80361d7470cc93b13bf6006598b3296ca81a26c911b20ce3180087705d40e400a3a9737c061e2b2c697c01a3ada973ff5c5cf9e4a480be7932de3617be141fe15eb43714727f6137e466d0144c7a371798be69322d71f3c72a7f177ec610cace3b09a15604ffb4409985192b104406151bd1fb4be53dca0f4db7da5bef03f57d91b63e6a96d8b79e87d242}
\pessHexLine{971b6f31e2d9b2316aa6f8196c611963c522b770c5cf89be09d6e6f4b6a9dfe3c9b9c3ab7dbde02b24cda1610234e50320ed3dddf5dc18f8145ed29df492296bd902538124f8f17dcb2ad4c0968dc1445a08d67f987ac1e11c57870aa2ded7b9ae27da51a06952d230eb8e7cd8a2808707bfabe6d9b05dcdd41d88eae8769e35b90a6c55aec1ca9078d3d2428b2683c676d1ac92a335538d2250391017412aa6}
\pessHexLine{900f969f8b519bf9ce7e22d91a7d10856f78dcbbff8c7606b9d90c83473b3bedbb295be6e95c30a5d0c06c658c61adc4dcf87088aa50c5420b590ecc2d05154be8ba89820ef6b2100d622ef415c3bb0c887fc162ba04b9c24b2f6e2f94ec1554226783f63dd80edd1560b1954a253904105d3ad5b54b57b67bb867ba7aa4f3cf0d2a9195ec2943ba67f7a75b9e6cb376501727fbfbde51cabcb597bd6faa6f5b}
\pessHexLine{8c750f950c35225fe36a4e0a2caf3b166caa34ddf31937a8ad5d434cc0234dce60e7dabacf21d84fdf9ed9bacf78eb2dde34998b266ff7f1bbf1c75bbbe377bbbfdcf23ed9f2de6eef0eb79f3c1ec2f3908401c6fdb2180e7ddc3fb4e1a550e8329926227ab803604aa25b24e70286b0c654ab7cf4842e9c8aca5cf709c75e37dffec374bbf9f68fec7ac47ef8775f501eaa344d0acc079c5dd3629c009b8aec}
\pessHexLine{6dcef510eb1c4ea6f0cd2d9af54caf8bb72fe6a083645bac7b8bd75c95991a6b7b81f1086b3355c167028b9ce03e281e87a1721d1338f130be3386a2fb1506372e75f58c60111a15b8687b50e88324545a0b705f0b34959da966de84b26d8a6ad61bd4355c2c75bbf444c17af3b7ff3ae38c7a5a7031a35f07f0cfec25804b69c634c9d01d4ce91931d81463ab775d31a7acd4e982d26c4747184dbbbb953412}
\pessHexLine{5ab4de9d7f84f353ad9bbef028325fb0e04d5fde9a0faa79dbaf529c59b17656d2eeeeabdde636d60e87af61cd4d01ebbd475e13ddb215dd5b7dd0318d0cdf0847b002db340b959c69b30592256c0faf4d3410db79ad0d04e61f8a8dc05255c06253c0bf76057c0fe4d1c02053116e134a34f9d078405b7ae357e025b129f5b36be32cccde439c76026484596174f73df7a801d6dd4a78b1b953c075ee0e0670}
\pessHexLine{58c59f75ff6fe27f504b0304140000000800000021008edbbb5b1c0800001018000026000000486973746f726963616c2f496e74656765725175616e74756d5363686564756c652e6c65616eb5584d6ee4c615def7295e76e44c8b568281171acb40b72cc306c6137924c38005812892c5666548165555ec96c6319085614c7686812c032f92857d82ec73801c4227c97b55c5bf56ab47b6610f3cc32ebedfef}
\pessHexLine{fd1645d54865e013a18d54226565f4696df88aabf38a95e52bae65ab52ae67e21edd4bf98ab3ec3c2d78d6967c367befe00ff09219b1e6079a554dc915b034956d6d44bd825c2a300587cf5f2d4e3e3bc815e7209c22d0b25c7315c149c9b426d133cb8f5c7358b352642854d6c0ea0c329eca8cc4358a6baed69c640a0568d24ad4ac84926db4a54c656d94485ac367b504d97065a5683012798486eb96d5a6}
\pessHexLine{ad0e645dde8235936c38786f56b38aeb86a51cce4ecfcf3b383e77e4bdbb28b1864f6e1325b2d31b9eb6d6c48f78adf952f88745b942bb4c51bd609bad930bd6a078fc4b6da168c59e89b5348b1461d760c3d0bd066fc517b5403cab730b9c93b314ca1419bbdd52f48aff85a7d6b63325139688120328d21342479633c4a64e65d5b48625285e3b5a67c5100e0ced019c5609cf085b041b43c014a2d65100bf}
\pessHexLine{411344c56b8351b571eee04da536182de9cdb008673c1f78cf0d6fe0eb051cc1c56dc3bf81cb8f312ff00916571034784ce82d427c187046eae3e167c48caca081cb2bf842b3158f78d598dbd94c1bd5a6a6551c9618de6cac24e053792104d6d044188d6feebefd072944c81ad8145cf119c046aad778c6a32ff1c109b43c4777dffe33c4f72e6588e09c9e1c859577886f150699247fc595042c1684482a5e}
\pessHexLine{0d30c4c9b68d0f011158a1d6dcce525400d0d93401b60961e4d83112defdf853ded650c0f18790600c0b56af3804c1e111c9b2dedcfdfddfc4f41c3456fd9ca863a21e811b3b6f638887d72a2fef7efc7970cd3a1457cc4677b90ffa1c4f1670f7dd0fb00ce1ebad407c639d0b0afce53ce48347617f18f00835353c837cea31f95b4414bc791159abf15f1b8d1dc6e6b22ce5e6c120304826b6077f6ebc0f68}
\pessHexLine{760beb1d56b3de4206adb7392892fe34f15c234f58e4cc405f12246e9faec369f8306a141806b6755d62cf8d52a64dccb2ec0a5a4ded71a88d4e56bce9d336f67f829e13bb40cd57108750308b151489c38cdcd821ac0fbffd834cee00b91cc46f30cd3b343d85ab00a478087cc51bcecc1ef0f740ff48e05f0fb5dd83edd422d8af89e049fb48b0abb6bc0f76276b02f6ebfd506f41dc8bd80db143d64335c2}
\pessHexLine{35b680ae9912b6910738052521f202dbbd7339b886ac73fff225b78de8fa6ac69244f135960ccf73910aeae05834385d45d6f22fb958150846707d747c1d92d4a74fa50e7b26aced60d9637aecc7ffb99bfe275885d89a0d358c13a2749de20830aabda8a8e4f5cad866f427db8407339c0ba876399b354aac1115a0c9a10da38655903719b6aa8df642c291314163dd3ffc6019eecc9bc02d32b7a4058109ad}
\pessHexLine{f9c92dc6a2e4e653fa81233255dcf0339a6b3ac2b8d9cee7435948a9794c4a8a2c745ce056a5110e34ba87c8baa5e837c000a8ceab32b43fa0a25c286dac85341c8233a2cec87bd53d3d3b3c3c7cb271bf9099dfb0b4b3344a049500d92349f3d6e8201d61df5591e80d12d9ea220ba81f4f31f4cd56cedf502e129dc861e73219e15ec81baa39ef1c3217b435d46859856d0478a93910e4e110fbae5b54e206}
\pessHexLine{cb83368ed4768b8b9dfda27fbeb8721d613c414bff7ce1874ff0bf7fd9902ce678427388a6a01fab81d5778185550eb15b105e48db6735fe2cc330f256e5706c79019aeec8d2314bd753e189a1939c70637383b80d79485dc7371d34d5f3cc0763e6dec148b755acc5aa6274a2b989b035c57838a77f31a032bdba0fa22da258b60657bf5f544b5d02fc8a1a718973fabb1788d3f3e257d507c6dbf597516666}
\pessHexLine{4e721879b88ebb5b09cf3e526ce323bd334fba6ef3d567322313d1fc8fc924e21b9933362284d34ed1905b2fc2b05363750fe60d0993f519833fda1aa76fe6c24cebe7062e07a0a9ee7decafa69936d0b8baf754f34967984f37ef9124e4412978078bf9752c735fa4f842d07503726f89d5ef13ba87321e67b8ff4132f122b752f0477c4234f88d01e9a5dcbb6391cdfb18dfe063721be318e6daf6af2d2887}
\pessHexLine{ee051f3cffd0c172b9bf81c522cfe705d6d70305e696fa5f505fc1e806e2d2b19408bbdb25faade5b7954f97490f171155184eec0e9965d8eda8e38bc68375b293b94fd3adccc428b97b9a54f8ebbfffb1a1bdfbee7b5c6663da75f066329136dc525c5f7729b795dbf777dd0145bb745956370b1d5cf19eeb1060e0e0f039ce2355c5755b393b1df796e2e9d23652ea5e0423653b6f53e158b65df5ec8cde12}
\pessHexLine{e656beb130bc7be1a4a4ed88a9ea5df9f6d87d686627789f9c6e40ef698ffd26fdfe3337c0a7fb44ce4489553aacfd68ea2327104e68f26baab4ebc7c7934f24d17dc2edd4238a7b3cf6065f0a6a56b65990db04eca471f6cbb96f8be3297af59ca2d0b123eb76828c7a254411b870e9eecbce4e0486fddd6e258f081beaff2b7d0841fdbbd1a7f7cba3a3c47ab713d5fef619f4c6e18b04d7fe3e72dd8bfde1}
\pessHexLine{4ba61710bf4ef542277a93f1789d0647619a6fd1f611c5e268dde72d3cdce01cb0fed5a27c77002c25751fbc8323b328ba707706ce77dc7b7ddc87cc9d8bc207fe3e38fb9aff1636f7db3e7dc3b0276fff06c9dddbb7899ed363578dc9fcf71f05c98e6e9eec1e050fc5141b69a2692edb369b90d2f79f3d990aa405766b463c22acdb1fce6cc7dd15d3d194187fe4b1c7d86a879ee0b1e8ba00fd37ee044eed}
\pessHexLine{e45345ecbba13761eabce5b35ef958261865f73121b4c08608c558cf3b5d1b8d06f4cc06770dc5dad6bad5b08680522aaa7815130ab48255f47d05a9b035cc789dd1ff7bbf6bff1f504b030414000000080000002100a94af89a22070000b912000022000000486973746f726963616c2f496e746567657252616e6b436f6e74726f6c2e6c65616ead58cd8e1c3510becf5314b7ee30dbd9dddc962c7f211148}
\pessHexLine{2b40044e51d4f274bba70ddd76c776efcc40901042088e2038222e48c01370e751e649a82af7ef643624883dcc64fc53aefaeaabafeca8ba31d6c3bbca79635526aae43dede55ada8f84feec1d2b368bc5ed9357e081d2ca4b2884b2272be521c719b704a5b3aacd955e83c845e3d5b584ac342a930e4c01be94d0368db4b032adce93c57d9195904b91574a4b104d53295aa9415e4bbb83929dd825f0167855}
\pessHexLine{4bd37a102bf4ceb1a5acb5566a0fb6d5099cdc5e68514bd7884cc287f71f3e9cba7dcf686f4db5308dd470100ebc23b5936f2b1dfef156b5c6b07d595ff553c3c847f253997985de7d68d19b77852b834597e1570e6fabf507189b4097dd6291cb02b4b0d66c20aae102f6dffc1ce3d7070d5b88e878a863d87ffbe3308698e2d002e0296883785cbecedf3ce04c2d614b43aa80120d6d936b51c15da8090b1d}
\pessHexLine{e6f7bffec1c3cb72ffeb9f202b278381057e66a66e5a2f56950472cde2f91422fae607ef2ea1160d8f523ac9740c5117043ab668acba1698753cd1585977f1a5aa28e08b2ec62f2172cf868966b6381a02840b8c087a706a7070d987b7fff6a7f127e19164c2f9abfb10bd2f7c52f9d4a9cf65ea6455a09d0443d9b2d7ab1d5ac495c81d071bccd50c43a7ea061e85e31e8f60ee708e1d59edd2b09760dd117e}
\pessHexLine{776b9ef8fbafd9de65b9248fe4d653c48f8f2f09c300722b320f458b547e424e9410ad766037f0483e79fc5a37bd4d94bbf2086c0f286525dd48b52efd2c335149f09edead8f0119f5b9a47c25fdee80688c60466727633efb790227be5d0fe855d2c3867ebd08e8847629f41a73b4ffee07c0ba7ff60007b72052c524cd975d9299af67819ea7717c99a23902064f76d227aead53f9040fd56b3c2bc4b18909}
\pessHexLine{57049bd6a1eed0824a16186634e1600a699cd48d055b54f1b26eab14835c6249a684104d4359a3464df7bb129d1359261b8f3e6ea0b0a6eef3d29da9483c301edccd784f7cb0016b4e7397e5230e818c833b9f4b6b3aa3c41a52d213d4b64a8a02e96b2d899f08da887ae25a74cb3968ac598995aa94df41612c6b1f9245a002a3ceca2d068872a43dca29ab26fa2bad4671d02697e044dd546457f3042a1f7e}
\pessHexLine{e32996f3f799361bfce5d1287e340697b0962a9db719cbf73d96ef404456ab8f774d2749de34103538f510d3f65e9641747ab1ffe69718ce48e9ba8da7bc169b80c174471532ab27f517f920191a8baaa3352f79f52c286367239fd88b729c3ca6680afb4885eb46b3530bfc039d636fd22524ec7d43496ba8e487f1ce537694ddc21551ab1522cf3d219a3a19c709e1df55ba627966374244eaa8a37d7e236c}
\pessHexLine{ae951b5bc3ffeff85c1e066423db77b27ba201f6621e88e9f70236048f2ddaf4aa4a7fa3b29e0e235ca51c7f1f5d086ec4e1b077382f9b8e0f331ca2e21811985617ff259ea80fe85f429905816c42e5ec160dfaf92f074e95f5d68b5066105f6e2146573b7884ebbb796a361e6b8d05d1703f1d4464491fa9c8f36550a449db209563e126f9481be39811f112468706cba839795a28bdeca497cce369245174}
\pessHexLine{17dbc1449233a3d7acac381914710bacdc2842cf66b763418a87fa03a24fcade5b29c7cacefb0c9fc2fefbdf0e88c44bf7dffd7e7418579f0d6076d285b70f9e1cae0363dd84e6db2428aca89d7e3755a8b17c54d95701f5c64a70777c21ee0d9b1e40642697a1390d18855fc2a56b24e68d94bca1aefa86d44d87eb47d79c038ed5c028f487109c0f1076c18a2ce8128e77c871418abe68b986375060a2c970}
\pessHexLine{6db4c1cabab87c8008ac2f2ea9c652f2121179037b9e479c1c36c8d9266410627b16e3ddb4bf3bd9c0a4287dda85c2a3213f954c03db66a311a645c5c9d98b58e0224133e10e7dcccc7968c19f84d2081883c12e0a887278c248cb4f17016bec861a05bcf165021fd3fb03ab47619fa5bedc3a992ff08227e941c37d3713bc5892c1fe3dd35879ad4cebf8b5c47db6af17ec0b2a535267bb97ae96d07078f2e4}
\pessHexLine{a6ea88726eccb7a33be7b7827da2e04b944cb8e4f251cb09d59ec29bd3bac98f55ce151d73a31a0ecba4b5b4f0659596f797022f2a256dbf3a6068df9523d7ae880a782ba32f544ebe98051a8c55346c2769bd9a11f731dd92caf1b815a6e26ad6649e53a6f1a0517d4f993b3afa3913ce0323c9f9b4b2ae0eeb6af4adab5a7c31e0b13360f9461ae0eb6b7b8ea2ab89f9179c0ef639702690864934630efd85}
\pessHexLine{561121acb9ba2684f75f7fc5af1d6c3e0aef90581f31dfcbbbf57c8e2413fda37e487717f0ac7da57d5de78184e859ffc8d215d61fbdcdbbe62967f2376427c5c248399af4502f97740db97917b67e3c2ebe35191ccd701c1507428d13e3e72747d1011b1e18ab2e19bca3695d496f4d3fb8813c23d482077d34e37bb067c306fbf073a520e21517109d8742bfc37e8ed2305c9ecec2fcf9acc5e6a1eefba48e}
\pessHexLine{e53491a5b06671409399b0743f9820813b77ce274ce97842240995f85c9e0c604c712135bde93f77fe01504b030414000000080000002100f4f17537ed040000a50a00001f000000486973746f726963616c2f496e746567657252616e6b447261772e6c65616e7d56cd6edb4610bef329a6372a91e8c8ed49b10bd84d8a06081ac3f6cd5089153994b6e57299dda57e722a8a5cfa003d16b9f4d03e41ef7d14}
\pessHexLine{3f49bf5dfe98727e0001227767be99f9e68f52d5da38ba7a797393dcb030d9e6d6888c23393a7fc195e58b72ad8d741b752b6a8ea293d957744199a86bcea910d2cc56d211b44a565c39e1a4ae4817a42ba64256d2311951fd42b911bb846e374cb2aa1be70fd71c2971a09c6bae7228506d782b756349af2c9b6dc0b209cc39a95843490e57ab9249404b9465c0b7d1466c99782f32571ec8c18e158aa9a932}
\pessHexLine{5de5d223891206f44aac6429dd21a1d9495441c4d608bb8df755e578cde61a782fe06ea4e11805122e65f730b0f15aec1e9d5cf3cf9c85f03fe68dae0c42f841d84d0b6a33edf9bb94eb37351be1b4b15124562b1040de3cc58a1674fffe8f092dcee97b588f4f7f528995ef7812e55c90c832aedd482cdee329a82ae8c09eaebdea3ed922ee335291acac1315421d41c3d34ce69ecc2b0377e20e5505ab4553}
\pessHexLine{514ae7df2261059b579dfa85a578d0a23805763a9944c1298748af59e4de841b1c437d58bc041ae2de43e7adbfa9035dc3218c9a40e2d813af1e45954622150a2798f5c67c411d195a90cf49fc08d4a346444ad4e1d6bb181e46359ff832be84197fd191ec1d8c8778600521a2a8b461152ca7fcf6d8386c50eb933f3def3ae4ba0ba7a964a14d289a07c746413a1ffbea0010b3a33b0f33fd8c836907b5846c}
\pessHexLine{a8f68eb2b40476925014d546a275987a7733dd54e34ab97bf185c42fbb4862d49c6597c0da362964e9d88ca42649264c8e28d5e07768bfb6977014ff285c52bad473995a2e0b28252543ae6447ad082c00c6bad72f5faa55ab3ae981c0ee82bee8c2f9f816d96d41832b9e1847fbf0643199305a3012ee3a05c52a6dd1a6a3130f3375a6e11453657c01e86540c21cb110c8d0abe1fdbf7fd118ce68dab496fa}
\pessHexLine{74dc7ff81bbfd077d3cdfefec33f1e2df11e99a2c46baf6c5a6dc81ea6a39b1ee69048fbda455d0477fc76f950801819a9e9a6c4439f6d7c869f9da9c7b3a0cd675f9a9364c772bd4141588df9b89fd07967570e5345d1de570f9a684eb34fa8a219d1212738e3d2323dfba87853ef6ea06ccb58266d2ff4959bf60e8ccb3f5e1d827628d6e5f38e840deef6d45859ad691e1d65b315f4fb68860551eab508c3}
\pessHexLine{56660fcba20a6b4089bd548da2aa512b5410565386a561690580dc0611a79d28a3d172009eb57eb7e89ddf72da400cbb079da5b04ab63c05785636b9f70b64ccf283c86139ec341b364b9faade1964aa35fb71b6ba0485eba7f3c5fdfb3f27f464603d36fd5af90e451e84264789a0fbdfffa2f9c9d7a79fcb02c8076125a70efe598cf423c83484dae20ec2aa295328f83f5da4b052f11a0785f3dac854adad}
\pessHexLine{e7014c3de87449c6a82a1bc369a0b773a64fbc12d64edb7934f5dded0e3587498286ac967def6f404cbfec4270a74fd4a8b7830c1cf0477eca841183f744d50605f320e3b95974f31c653cf75bb07d096084f25f8b11a491c87307da8dae24941bb7fd2fcaaceb146c457818b768b3f9d3f9a48344c1af0dcd9f8fb03be92723f95eda5353eb5d6a9b2c9b06b39e70ac39b51c547dfc69efd5282d2119a7add3}
\pessHexLine{037139e28d9f850a3a1bbe1716fd57c451de86b4c500cce536954571ffdbafc09878227bc80639351ef518ae2d52efdb377d6eda8e4d95ce533fd4315e367a779c472fdbf3eeeba6945568dac87ffe7df203ec7f504b030414000000080000002100b31e2a094f060000820f000022000000486973746f726963616c2f496e746567657252616e6b5469636b6574732e6c65616e9d57cd6edb4610beeb29a637}
\pessHexLine{d26218db482e4914c0f9830b144d90f816b8c48a5c899bf0afcba52839cda941815e0b143d15b9f4d03e47dfc44fd26f964b8ab26424a80f1639bb3b3fdfcc7c3b5479556a43e7aa36a556b1c8c26f0b239752bf104a3f51a69e4ceedef986ce28d98844c56454fc5e1a12752df37926135ae832275524b292f857182a75a20aa137b480069a434538b948252d54a18ca416eb24b432692ea18ce2b2294c4d5a}
\pessHexLine{8ae4ee5c8b224e034aca669ea96219904812655459902812cacab29a942ba9536c0ee19396ef646ce004cebd87a6a26e7259134cb299f734978b524b32b05ec8b571ce8774e7eea410d8598958d2abe76fdef441bf869e0bbba99e9408889ec9a2964f947b38cb96a5f5fc3bd1de905c880aaab4cae5b9a8531a81f84a974b2df291bee1d06beb3f8737b2ffb42c8c2eb3b1e89916ed6492c805210ac04c5e4b}
\pessHexLine{0fe8fad3ef3e7e5ec0bb53faf70ffbe09dfed0fa74fdebcffd9bd74e4f7c6c9b4d883ceff98f8d5a85952e93a7659e5344911f1a80577376e0688253764f2ff62087434b4d5e55b651ddc4318cb57e586ff2dcef7cb2197d30f2e9fa97dfc8e2e159df7c6aad68eb1f9cc54678f4131d0711cd1e93771c9cf856007f036f1e181f62088832945ba5e50a3174a65a3276c17360b484fdbc233cf1bbdfd3e97df8}
\pessHexLine{86b423fbb93d14ad44d6c8918fdebc870ecf06cfbb0e03b1ce86b5684124eb951f9e84d0359bf3ffe9e991d7bbe416d84bbdc86e58b7d538327ed0208d749dceee1fc1286b9b6fe0091aace92aa5a516a563a1ba92ba64f0d81ebfdbecb4a45216967323a0fbfaf3df705ba8ecfaf33faccd3ca45ae515bd655b814a83ef8509f326b3a9b52f68b92846750c2f995c182bb9bc11552e45318e6ae12075458894}
\pessHexLine{5f7ffa7340d2205eee1baf2914dad2f6900b9fe30fe5ba4233404b5390e10816634080ffcceaa17d05d69e3f68587c156a56996ee9adf32ba81a2da34ec5a55d1ce18475a73dd81abfdc037d47a7d36581ed14c6a92896f220003bd1cf6d477c1d5e3d2663d4c67db10321fe66913d918a952429e274a711801be2b0bad60774ad717e8b4c59641b7acb3abae8e45a7000cedb8849a653757553d515278b09a4}
\pessHexLine{2799fe8c64ead96ef46981362eca02c5573546e0bea19e702c1a5b169c512e2a2bfb026c23a476a0d9adec6c57fb60b19dbd9142c7e985c6cd112edc15695786a2e3fcdfb22b723e3160a2aa801f0c21eaa85c44433a15d33f2d9c266739d8bb7f4204ec0e0543375e768c5cc7dc98f9d6ff0fa67bfe38e266be5828f78105cb5e56b64f2c52f94186461e644fd21193f43a58d7ccd2a4169442ff9af9ef51ce}
\pessHexLine{d72d14d5652e997dac3448413fc13ddf55ebce9fcc6a69495ecbda308ad6fb9cd6f5a1dd5db5f3d6f024b03fa7d37b23b2e7c33dd9c395819bd2817187b80766720653d4c10c938b2e5bbcd9427a8d4183584dea1f2015f3052a362356d8d231c3e6c838b54bf34d148b1a73cb7c04e2a3878f1d01b17741ef4cd08d3c8188635999601e74fe82c82f6f60109740f32b2018877f8ac9e12fba77640ede3c07c2}
\pessHexLine{ed7a3e93d1ff89db72d0b9231d97ed11b3b05b8e88ab4c198b48b25de75794d852f0807a87ce0ad019c625aa309ad2bc51595293c4acb8b1cd1bd2cb42769565cbb3929a1bb1eea75266180ca53546c8098f9a4e014f8e1dd46ec80c8947d93966d604c8c45993206f680c6a35ab815ae254110661bdb183669f94b81beb6ace09c66c3c0c79e1463d7e94f7f5a8fba9f0a9a8dcd623f2ee1fe561adaee4143c}
\pessHexLine{3d25efded1fe361e52388127184bf657ddf96d215bfc2d6ff14dcf6b5155d6615e694af37edd58df0eb864b550532cca2cd971f921410b86f695328395f3de0a4a85870df01d36455a2d5343077c0553e36891f18704d75c3ffb6ac15b3e9c71256f2af991bc1d284174c998e8dce8cd5f2f6e1ce9282d0a420dc2b1bc763c486c5340683f15b897f7211c67617a5b0ea68eb740a535be36c0f9abb06eaaeee6}
\pessHexLine{515ddbb8483aef3d6b51f9231aab3acfa3a16a6e8d791bb157e16914725f4f37ac557d8de0d36c2cdd6ff86adbf00cd7ac67a45e61d069e8e620071fd2da01b8a580f1b4b07fb2bbe6fa2914f3265cebe4dd0db99d42eda23720d2b7112cfaa3fd0e75008e2356de5da88aa2f19802f7d4f091d35b77d5c9032fbcb09721eb82b8cbdf8319a7f01d23b1035e97c0771830fa23b9ccf9b25f715691561e676efb}
\pessHexLine{cefc0f504b0304140000000800000021008e73a4e4fc090000721d000023000000486973746f726963616c2f496e746567657252756e5265736f75726365732e6c65616ecd59dd8edc4815beefa7385c20d9d31d676602529464166546bb5a046c46c9a24844a3de1abbba5d69b7edadb267a603485c2094e50e24c4e522b417f004dcc39bcc93f09daab25dfd979900172851da769d3a75eafc7ce7ab8a5ad6}
\pessHexLine{956ee873659a4aab5414c98fcb46cea5fe5c8aac50a53cd76a29f46aa4b604cfd555d53c4f5369cc59659ad1e8e183efd10b9da912f254f328e9ea9a6a2d6ba145a3aa32a12f7349462c25c9b25d4a7c95192d8559189a493c3618aebb15cb4cde4c480a5dac28ad8a4219a820938a9244999191695566bcd6659b2e64639cf6aa966e31cc69cb869461ad23d32e49cba6d52596b95ce15b652489628edd34f9}
\pessHexLine{12935f61631833ea9d74530d61c986525914c6aed86825a9ac326946d5ccdaaaa5698b469573dea999902ad3a2cdf81da34adbad51261a91d08387a3121b37b548259d7ffaea55e7e9976df9529aaad5f0e46804f34b0a5c4bbbe3b1f9f9d4b980ce05b67faa74936762e5949d555acb943de2359ef1e660e3a7655ab1ad4ecca4f8c9e854cd5f580f561ad69846b7299c26e92522799d4b2d47d445889ed0b9}
\pessHexLine{8dadccf07108c713fa128ec22717ba27f4a2b6f1f8199c712e941e8d3239f36921596f746d20f55376f6ed6fff1453a4f1ea9e6efa119e1de38527fcebcf3c4c4f4eb048219bc1a0934e2d41e58df1c3de8e139a296d1a368187fda4e46810441a426a2157666d7eb0b513a4c6b25605420f69cc4de4b26e56108c6ebffd5baf7232cce1176b407274fbeddf279dc8318dfd677e822afe1926f1db513c1a218d}
\pessHexLine{90954b273abd12452b3fca5d300ca605bec65c8d9dc5c951e2dc724291ad34b7e338e99de596945f53920c761455b568ebbb0dc9f9f1909e91deb6cad9948a9a16bdfc957dfaaeb398bdced80133761bef74386b4eab2667e9a44b037e1e62a6c92d75856974622712a1e254d67665933845eb9ea06843e8b2554506751bfe2a19164cc259137bed342cca5b18cc6477da7981005c35f8b72dd5d7ad9c16b29c}
\pessHexLine{431a691638cff9872227e383e824e9f69beff0a17bc39a979c9330b4b595cf2b5e03e7f0ed5754aa824e3e213d2bec2bfc048b5842e5f86eb7900a234d30696b5a3f714528163f0b208036415589047ae3acbce806ea4235f4ece927a108efca9b3c656517241a3ab052d552cec5e016766ee894cdc4db868968a8e23bddc426096f134f9bbc42abe39e96183cf87527dc8280a32ef727a1ed4b515f506b184a}
\pessHexLine{6d5a6e07714de16bf8945f289ab5256ca75597fc706f26539571d861ea2ac6d6fcb2fd56f82ff7da07f4f352cd2abd24c0f503207ca5338444ce662a55484ac218095b4500f132b5ad16fefd0a79f7956d478cc218fe4ca4007b942c9cd1c82e337d61c2453f38c8c7c707766cac136e8fe31f1e70f9a26ae6c7e3a3787cf4788814144eaf2bbdd8050e81dead884539dc854f4374385698e1e1225ff2d4f7bf}
\pessHexLine{41a6debe7f0fb109dd8492d7ddbc0f82deb1951d36ddcfe2275004bb3def8183c096b14fe35e7e1cc88f1ff599948b2b49791d3422e78cae9bb871b9d68b02095b71fda2f9b29fb1e8fad22e750843e8381b96ce7beea5338ff03375b5cd460c734e0eede83fffe1caf34dee0b171fe40d5c45d11782d37d6ad545e04fb640a1026bdc7ef397c3384e963592c8c941686a6431e3dccf659c345a002a38c2716f}
\pessHexLine{b56db52cbd6c0bc84dddcf0c4bf9243b8e5d110775e46a6050c18c745b8b56f3bc09821799bcbade0a207278dd659cc98fd6736933d11f51b7f378b4067643ae4d3c3fb0819af499c6ee2c0ba6c60ca8b67c5f94d2724bae5fba8487d27c027512cd4fccecc8c4b24efba923a256d838a60ae72423a6bc96825838b674ade2fcd5dc94405629cdd1b5346a0b9f6bb12a2a91f5d5cf9deb3570c378ce46b7bffb}
\pessHexLine{23d7a7ed0b8ed930261dba7767177f381aa7c9b1f7911b73f6036f2eddf8a05904cf97034ea8d24860ebb5fd0eec19a8c04d878651e3cdea4a7a5014b9e9c4f36ea8e1cece811b041af027c0d68e4e98d35c9620b8857ac73c7d01d1be33be93ba62fb5d8904fdeacd6eba9d383326fdba139165c80008e3f870117432d66eda34c5f24397b5597c09369eb19df81e2d1e72d6db9061f9a86b068bef1f9fa0c4}
\pessHexLine{e2a0373be3867266ff5931fe1e76e33b4c47e21638919cf19213bbf0245f0c1bb22dd99978fbfbbfee6acd41be73607671d13ba339706a4cda13cd01160eee203a6bf16db6788ff38a5ff2622f057210d305c6e79bb381228459f3510a06c73e018349cace0a137cdfbcd10669f2564d3699d1a48338ce2107cd1b61c0728d288a2e0c9bcd379335dc55cd66771c15d64b8c3532e80eb32d05b1d1712a3f361c}
\pessHexLine{ac637740fc7241eadd333450096cfea0fb9dfd111af64fe4ca7611de05cf7ce272736baf5e6b70d808a2d4997aff2831de9f556cd29568148cf410ceec8c33c35d5d00b4c50a4412f52ca8ae140a575bc0e76b0427620f65a39a8fb07c0f62723eeb22078c74d7284fedb5842b5851988a21df582ad85ca317543577856a461dc5e85b8133e87507c75d96d843189fb963f7c99db9872c098e5d0957e9fac870}
\pessHexLine{081baf49da1b115b118e58455b834d659d0b664d819763e65c8c05c7e0a48f83e3b1b37eaa3fea32e13f2496a1a706b2b6fb98ca1a3c18472163f45816108db08cec0687b1c7f106bfec123c28f86bb3c6600f437e689956b48ed37ae380e4bbbda76ace339ccd002ca655ee67e679e04733b698a63d6b73631c09e65f3b03bce6f61df0821e082ea2d911b9b375d741770361c243eb069e748ebae115900f37}
\pessHexLine{96e1f2a4786dbce92087cf6d2bca2d3982fcaa9707735e5dc4f1f669b8cb668713f60d3b0dde3e0c23d4d388dda433c8c989ffec17415ca64df59c91c57d7195d57dbb5857391019a6421c764b00ac9703faca8061e1e679b35d6ffd19efcd17f2174ca8a26595b5456be8cd05d5f185bbfae96af22d9e3e5325061cb4f4f7c250c4b7a0a7c8737b5b476f633e6c0c35cf064cbb6cda6f45c4c7313a7c56ef35}
\pessHexLine{68b88fda6554800ddd96ad392cff761f56049db0c18237c82dde9b3b4a45fd1ea78adb216b83916fad4adb9972fc7b6c6f2d5ceb38e59b276e9f977cd565ef9becd120cd65baf0b7cd680d60795bd7e5f82baf2410d888655dc86cd45fcc27f452d6d25e0b14e252fa3beeb6e4ac034799b5051f19dc21806fb7895b4d8a863397ee04111cf9cd9e337f0da0c9e8fa2363f1cbc64df83548a3a8a50f46634f27}
\pessHexLine{5d58fa6b421bb713f7ff0d67781e6280855d686fdfff81d4641ba2a3ad80baf514a87602301bc0bb3988ee7b69c0ff8ef75d140c489ef555871751d7085af4199316070c805746c2686eaf0a0037d3de0b1eb4eeb627daed931846ee1bf2db1def353fb2cdc41bda96ea2aa61f4d7dd7e0cbcd10385dee2b9a0ea9dfdf0e59ff4ff1a72f0624eb947d9724b10b4c5fdb5d81403ceeee1222df08e600ccb97eea}
\pessHexLine{f5efd0355a4f53cfbbfebf13f59e0ce383e97bb491be77d20f97b71bc4e37f98af771ab0375db7ad720affbb540c28a34fc67b65dd7d324e0247f7fe0fdfbf01504b030414000000080000002100b84622f606070000a613000029000000486973746f726963616c2f496e746567657252756e5265736f75726365734275646765742e6c65616eb558cd6edb4610bef329a6a79212a35ab29d084e7d88931829}
\pessHexLine{d0a4815da040038758912bed224b2ebbbbb4a216bd15417a6b0bf49c4b81b64fd07b1fc54fd2d91f52b42c3b4ed1da3028edfcecee3733df0ccdcb5a2a034fb83652f19c88d16795a10baa4e9aea846ad9a89cea473497055511f7ca0f2a22569aeb56f5092585e0153d6a8a0535ad56cfe54359e58a1afa88e786cb8aa855147d72e723f89251903555c4ae422e1bf4a734c8391894d48ad644d1026a7e2e0d}
\pessHexLine{28b9d440aac2c9cc52826ee673fe1a0c9909aa23629c80fb238196e29caa8f35e44c6a5a8122056ff4c86ea929cc70ab02bd290a4dc5e7529520511db7e425b59b4482cca8804211dc54e3f9f47cc5ab85db421b62f0549a7f4bf1cc95368ae0aee8fbce2751454aaa6b925378fef8f4741b96518437ae602b74f0502a451d460f72d4d5bd851352bd82e716092ff26e748e8f028ef8e20b87a3543ad2d464b2}
\pessHexLine{7690d2d7b5ac6865b843786498a29a4951c07867b2174578dd73bc8bbd9554b4f44067019cb88203b8f8e1d70462c4e0003ec778b6df832402fc8997dc306e95977a2468b5300c2e7efc0d268399bbd411371aaa040e9cb6c05b3238385c2b77cb39a9adc01de2217e6610fba8014b60e9d4ac8af51d4f07cbc1e4e574bc3388d9709cbc9c24f8b5bf1f5cbcfdddaa8f845c4c9ccdee7039b2311bbaed67abe8}
\pessHexLine{9ac3d8c513bbc846983b983cbd6304f1a9155fde0f258c9c5378644521093316a29b611e6362b8e4ae7033d8010f5a6ba5a42cad61d8a90d014b46e35685294478e75377b267c484b365b5c448cd56204bba2049ab2c885a50d49fbc0cb1e84335381d382f8f4613fced3658ea9208e14e61fd0b9359b4324dc51c9609e2d32abac3a1731f837683788d6fd2010ca096f0a296cb8c14451a9e67f781d4b558b9}
\pessHexLine{6b948dc804cdec43f10533ce88be26b9d9140b3a37300dc744355f7a4d8e398fdffefe0b0a8dcc03b242cf2fda243a73fed6db15fcdcfa93f3e0356495c8dd070877ba9cc8762dbe8260d20662f3883637131f81e0348343fc7398201d910a4363974e06f1b63c3e4dee8342aef197f2b19f75610917705109d688f749324216aab48fcd1ac3ac944596132cdc18eb7e09f135c5956c2d9310421fc48b373f81}
\pessHexLine{f77139d6c1f4b06f385798ce2e8950942157639a2ecf82331b2512c27492b6074a3b75fa4d864f6b75068db6a41b4478994afa2cc1943f389c24084c623bc91d784c7266b145d08bd0387c5359b717e473592d3418e9581cd1698800d21859226fa2a6b22d26eaa595eb16986714fb4cce9146dbce644f25688f5d05700db514ab4a96ee5b65f5225ed58d8175f1a7ce1a33c5f05aa04bb3f2014bbbbe5635e5}
\pessHexLine{0cfb10eea349590bbc8c6b44beb9b4348d04dfd4d952aa571b242d3778ba0605cb4e81d58e416a4fdb2f9ed1afa99210638a3402f300edebe4eceafa8b33b7fe9df18ebe87d890da92cbb1bd255cbcf9c57daa3fa81b785dd76e8f029dd441afb3dba4df4e90dca29938229b0cd8505e111556d426ff0ddda7084dc74a9f5ad99562edc4c756bc87bbb9e3eba6f495a0fc637fd02b18341c8ea79de5f65682d8}
\pessHexLine{b871272ef8c2ae610c5c7892d104861b321ff7200b35165fbcfd19781a46aae231a6952d031a08e088573ede21961c11c5fb2757ece330839d60dda3bec2ac20fa957e60bcb5c5acf380fb273684c1053a89275384648a2431b41f85876d380d4fb1decffe98c1d3417c0f0d7693a119c4c783a708561fcddd04c9f1fdbd7b6be4b7c5fda6a8df18f37f1bf1f78c0ecc56ef18113c6d5b0bb28b257b244f6c18}
\pessHexLine{99ebf305cd7941bb46cfea92bcee158f335d9795ef0a3ea1b6f5aa09c4b79e55123b2cd88de5cce0c00b17effe6079cac4c5bb3f3b08dbc1c5192e37861ce6c0ee66b8a7feb02cefe47392a31c93fb9858fac560f4a0c5e46b2d8f7bf34553cded3cbb363abe7f691060295aa5c519e0fbc1e0be1f93ba0d77aeede1630c6de2d1edb4c7d769ef6d284e6e721baa60d3f9eeb5367bdb0df6ae35306d19250ef2}
\pessHexLine{ce62ff3a0bb3991c3e14d6789d687731349eca595b85a195af9bf4a6638639dd39b8870e8473206eed40f41d4cd181b1605c2605ff42b045d0670b78ef565b3df8edfdf8e830c2f1d55ae103e25c9635c7169d61f3ce684bb1454bc89649c09263b22674dfb41d772a27c79eec5492ae52c380e83270500ff7f0cff2a7cf1c9709833ac1e5f56761f91263d5b167d4126a7c632d599be13634a3dbb1f7f0768c}
\pessHexLine{8dde2a2416a2900cdaa2dc49d938659394eda66c2f65fb29bb9bb27b299b9e451b538efd1f02627ac3cbe8070d39ffcb30f39fbcdabe67ca683bb2c7e32ba9ecebe107f6e771bf3f63c0e22d9d8b0df7138ca3ed9fd32befd46d35f5e8fc308c145b99bffffaea9a5b7857dc747abb5ea728c6fc06d2eb8d8e78f6a4471d3359ac6eb2dc82c3dad5fe9a470311b84a0e89196af9ea8cda2beeaeb637ebc09e2b}
\pessHexLine{b5d7c2b4a738045ffb3fa37f00504b030414000000080000002100c2f89d6a950500008c0d00002a000000486973746f726963616c2f496e746567657252756e5265736f75726365734465636f6465722e6c65616ec5574b6fdb4610beeb574c6f644133ad8f46dc2051632440933a768002310c61458ee48d482eb3bbd4c3466e4590de8a02457bcb2540db637e43eff911fa259dd95d5294e4a0017a28fcd0}
\pessHexLine{3e66e7f17d33b32b59d64a5b78248d555a66a2481f5716a7a8cf9aea0c8d6a74866630b873f0059c6aac85c61cb24218c3b220b4162b0313a5c15e2194284c43120722cf351a0339662a476d5278a0ec15e4ab4a94321bd45a4db5280d882a07511450cbb9b2a0d582963442a6cabab1644935d6c81c9df2570dea15d9566c2285833b035286a61619c2e9c3f3f3db1d57355670caeaef6719bb14a41ea1c80b}
\pessHexLine{59e1a996a520bd43a5356656aaea4c54b3de341cfb56ba1989fea0746e48a0a9acaca60f2b8a903e816ccabcc1130ab0580d06c6ea26b3e4293c17e3020d4435947004eb1f7f8d6171851a07e0033e82fb8c224427b2821afefe0dced422a6ddacf3c19d7b0feb37bf74243c20e17230c87102e346163944a44ab1b6ef884a6f864c6ac861d19abd788a2f502b884a95374563808ed4f1e5fefac525af930b00}
\pessHexLine{37d69f7e0d911535d284ddb4ce17e7704c4b21c47a47331c1d938e026de0f7e8d80fc8772f11763351777b431a2f4c5a6035e584814590a14c60190755aa2627154c9a0a241c7f131c9349547b6c083ed6ae21c2aa29510b8b0485f32088c631db8ce3f4eb38a82746497b2ea7d23ad7d4c63bd34c2672c9dbd17692a48ebedc901a125dbffb937c4c9c5b86dd3258902c6b0e1a22b2aea7a4914f81f1a4327c}
\pessHexLine{2f9ea87c07ba78fdee2fcfaea644e5886eca968896aef2f256d2c92b5ae01c82684ca3ad8c891da91123ae39cf353c87193c6b33249a6fbcfabe76a9f74498d9a990da931949cab7d4c86b84f54fef1d73ebb77f785d77db1daad60a72e54c39703daceb373f8786d07592b13bd9095e33ca4d45253deb27813bde09354e515428356b6ad75628e2b40e75cc634346aadccd5c78d1fc2053c6065eaf634f98d7}
\pessHexLine{b674daa85951fb43d27d1df63452f156102d93ebf49051c3c22054aac2381d4b6a5b5128f867dc96d2b92864ce89e66d3c83793c18100ea4b46c291ce1abcf6771d9cd998040db3e9d9f43657445e4c1577735b11a62f329e5cdee95cd92339aa8d9d33c8763771e602b7656d7ea226470c91352d241f4a0c966684dea1b95de964ab1b25aa24967b83271d00fb79ba7ec18af48c4c8b20655152bb808b1247b}
\pessHexLine{1e253e4146c44c833eb02b7de96b0a85a6b3375d4776cd6ddc6f6465685eb4ecca3cb58ac94827e4fab92af11e445ce85c6b54ea9c7487a9d3daa3ddcd99f4ffb1353b411f6ee4e10fcd2d98e783311cf76fc83488f797b68f6e0eb6845c893982c8b4a29bf2e6e307467255233936d9f2eae3078a7c4a4b24c2f39d16d3fa4b99eec0f66d3eee813e25577b7b91ccf7a2b671ff00595bbffd9d9474ae52fa2f}
\pessHexLine{e0828b7e9bd05129eac4afd168c4fa3dcc7a526ca79cc3277190247bb8257bb025fecef209d4e9652702608cc831b4e9e4e369df01bbd9950480feede8c3a5c8ec6357663b1a2eb78339692a77a1a5fce61a517124216f5ddd847af15d1b6e76f398081e724b12f498434bef3c9f224432757218a6e768f98d645a62d9bd61ea2e8dc0d6300d4fc57377a5ece744f78678cc910ed350074f3174eacd0e96b55d}
\pessHexLine{f5d7e1c491de4b5ddaa21f8a8c4687ee7398e6f4b7703b87748ca10cb7b420e4ba6ba256c65bc9143dff6445addea4665596207c64ae4b5c90586be2f29ebf27366d2250b7dd7d1d35f4f64b7bafbdf6a1c06a8eb8851fb094d31a6f3ae4b077c480b77cb813dc73b7ee675117fd974120868d9d4ddbf264bbcbeabff21df26648173b6317a6d75d2d1236b8b4d4d8194435b6823282de51fe57262fe91194cc}
\pessHexLine{f81f17217dde4241a35f3204dc7e02eba34f264abbb59d295c89ad6f235328db55c8855f0ca54e6c26bd9b7c74eb4f34742f113ca331a34cdf746ad47615a74404551352467cf2cbca3f504b03041400000008000000210089266f46960300007e0900002c000000486973746f726963616c2f496e746567657252756e5265736f7572636573456e756d65726174652e6c65616eb556c98edb4610bdf32bea48}
\pessHexLine{6aa123f9126832016cc740027819cc04394410841659221bd3ec26ba9b3363c7b905017c3510e407f20fb9277f325f92eae222291a1b1682e8c2eeea57dbab0592556dac876fa5f3c6ca4ca8f43bedb1407bd9e84b74a6b119ba4b1479146951a1ab458670f1fceaea215c14991a355cc81be39f642470f0cc588b9997465f0a7dbd771dde1beda52e9eebcce4f41d04dfc842faddfb93c69b4a78a35b172ea3}
\pessHexLine{4f0e4f65f1ba464b724bce1f4da7f08374d283255f0ea406e132d46cd7d81ced19f8126123fdd49b6925dc356446dfa07514900b67d75418301156d27bf2a049c0bc80228a5c0adf93014aa1a13c34512194339095c216e8602ba4221df69ec2f45194e3160a41f62cfc54c102ee7ff9ed6758bec21fd11aa856106f487861b11616f3a7146f9540ec3cd68ee42fc821c4577483783eaa9224814504f4e30732}
\pessHexLine{05f7bf7e682f2f432a7fff1e84847807cb159c7f0df1723599252c908b857424637d851e1a589c438e443a3e33646103ad5b39202c9298405dfc03c031826a9195d0a433b895be64d13bd046233b0ebae96cd2a4f3311fe7638e23609c2186ef1cc3e23b9756a20e0579bd4d168b63350228d4852fc78f9328a2408cc5aa0b697d23548327102b075609de93190ff9c51b7377c5396ed29cbb2fa16c134af19c}
\pessHexLine{9140b7742b9547fb92828eb78d06c979b43cf6eec8944c38af3838dbcb30097c6ede9035a9f386c7806cf60c127f52057b76abf81afa913c1042967ded9cac6a305abd81651bf84496935d1d5b4e26ec7708751d0cad583d138efaf4385ef8eaacf5fb6f8e6f8dbdfeff299ec3fdfb3f209ecd4744d40b2ef880183f1ef5c7be17be4c4672b8cc3e8f5426aee36cf5517a4b7183501ece46cbc1a61b8de30230}
\pessHexLine{d96d30ccf4e495a0a2376aed9a2c6b6977b5929e4f7ffd09f960e20c68180ad13fd046a115bb96613ccc75d7731cd1613caa23080e91c77679ff20af30e1db39ffdc52b685fbc42a8a336aeb4557e6a32d441187826ca98a4ebe452e6f5020c2f4b0614cf3d0826987867668819d76170cc16939042d5a0cd429fcd62e16540efb753774f090f8c98b623fb5d6f721890f373269f1b2d83926209beafa73af75}
\pessHexLine{0eec4d86db647fb385d6e1c6391ece5d6a27cee77fc8ecc4199d7d918c486f3c1fd2e74e2e7615efe7eae182db5b58ee4f16bfaf4078283e41e5c059c413a5f1ce43e90fa69bfcf703aa70dd7eb6fea4c4c8647438717cd54a6a61dbbd43cec36314d1df8f8fff5ffa07504b030414000000080000002100b7f137b9270a0000121c00002b000000486973746f726963616c2f496e746567657252756e526573}
\pessHexLine{6f7572636573456e76656c6f70652e6c65616ead596d6fdcb811febebf82fda6978dcebb49ae4600b738af135c112771bc090e68e0085a89bb222c898a5ebcb183026d501caefdd416e8e7038a02bdfe2dff923e4352af5e3bbe4361d892c8e1cc706638f30c2dd25c1615fb5694952c441824deefb28a6f78715a67a7bc947511f2f24d21826422ee43fa34ab535e0415bf9dfc886725c79ac9e4ab07bf624f}
\pessHexLine{3fe6890845c5d442a2633cbbe089cc3993194b7950d6058f5824c24ac82c282e19a620011f25131988f8242296ac2235a7accec45a16299317bc602b59c52c2f44cacb29ab62ce9260c5135605601f64911aaab6927da83938d370e94dde60b08ca1fd8382274a122b795084f1946d78668433b96e4555223ce755a939f2221519b65182c12428c08ae70199047ac89047d84ee9b1075f4db2005ae541c8d9c9}
\pessHexLine{d3e572973527d86ac64ec485acbe09f15db2852c0aae2c711a64e7bd4f337fd49ae93b5944445f6795c8364fb3504678b6034762232a2300f24454f367412a924b66f4f896075122327e58471b5e69c232c423628762f34af94016e5a4e4952f736511fe318737c05e19c8ab62ec349649c4667bf3471378690d13f07c21f97acdac9849b6820eac605b56b127ecfacfffb4d99383096309af58825736776257}
\pessHexLine{9a811734b0ef6c9df9fbfdd99e63c5eecc7e3f3793cf68f211a8e70ef1740baf1457dc7dec580fddad7e277a77b68f05d67c1f94fb6e6cbbf49a685eeebe7926b65b392f1cebd7207a48efd633e705962bc60f6dbd913248f38497662f08547634d8c223677fcf7938dfdb83a60b998505afb88a7c6f2b22c424e8a1bd339c5ad514478b20a769c74aa18d637dfdc8b1e64ea676db0817fc82b7666cc532eb91}
\pessHexLine{b18b3bdbc3ca81a16cf7b171018553bb78db5b3efb1ad61dadd26b384e676f49cf5b0ce6b1668f612a12d9e30d3a9796e384c982a72c48129f9beca0ce2e8c66b858db12afc7c814e63befd47af792ff9e179259a98ceaa42ed9bb3396db67b030639f8c1e7f60963ad04fd833240430f9fe1fea2d27d6a28a0549da965ec2b30d4c7ffd977f23b0562aae0f2900336c4431a4480a617d6c4bef04efdd3aab08}
\pessHexLine{22010dda119b6ddb6538db1b5ab7921f9715cfb1bd489d30d217dbcb6d45695dfff07726a6cc6a2c012f62d796927628b252d19aed08dbd66ca192edcd6d525c71613d7f74ea915b1c367fdfdf98d2e8d29c9198be5a7a33b854c76cb068b2db109d01ccc6e3e082b338bcfefc47157ba3bce1a9aceb233dd4391421fdb42f6c6fd62d8663480eb964183bceb2d59db1a8443541a647767ad791e920a0a9c0cc}
\pessHexLine{bd0c2a2fad133f284b199eb1baa48ca7346c2552a4cd204eb1277a642c3fe17e2eb7ccc78fb5ba64110f45c4ed66cd6a4bb4ca9dbeb65debd589966fc453041bebfa9948a68d3a5708e029fdf183283a63410596c6c8c7ca74771c2067d9a8014599259a206f4296dd3f96ac5b63d33621a6fc70dc337c90e7d85827c1dfcae2fc0e118a4d550459a9968771906da0f54c65e563738c46c2dd87ce78c8185159}
\pessHexLine{042c5da398e2596cd9bbd5d69b4df1677e76233c8ef59076366f9c4c5e8093f5630d23350647748c3545d277c6a27d459421ae8302416c64c5e534e6240fa845b3f115351d72bf71d4541b14ef380a5e59a7a4081e6c5d674c80eee037cab5c23038a0a5e4001d59ef8ea7ed619fc6d3e57418e304a21ee8a28ec24c884be556609310cfaaa8432af61a06a9aa0118a43e8e4e807656097d2333833acd45c2a3}
\pessHexLine{89722d2be49626006768b2c0912e098da995eb1a43382232e21a3091341c6cc09f2255c0862a4687d75e21e03ec1adb29fe491b217f83c01304a51fe0a1549b244905e6178e12d79458a97266d5e186b2e3c8a30f6e9799bf803b63273cfdbbcbff070ce803dca25eabead493b60a1ccbbf04c3d79c9d9954a48bd299ee6d5e560e274903abd3096128073e14566fe502d6c6a79bb750ff6e2c512e1c17b89ba}
\pessHexLine{5ba6122ca4e0e702085b0f167a70de1bbabd2681177e9b6c729f22a4e9b86268919f6f660324027734a7fd67e686a58c9801e69e22816e09cc5969509e97df543a3790ea166d714e0982ca98d181a2ba2425ee59125b1efd9a4860ee84eaccb74119d33a4f05f97738a38acba9827e2074ef243b6cc9d4d66847aed2cfa50057240b76c52e18a2ad43345d88030097fe0a8730eaa19aff73ccf722dd1a75525e}
\pessHexLine{54045baaf60052ae0b8ef62d474133be2724a26aaff48a0e6e029f0e2fdd40157a58d2b0bc319caab0336a8e278f0693c891ca2dedf4e860b0518e693dd4c34900ce3dac1c23acbb0684fa0fe8dd88017b1c24fcaa0eb1046907b2e2d194e1ce60336bd008a83e8050bbea279f05215aa49d82ded8ce1d48ed97a4a89f89eeee9b7a5ed3d068371de41cefca2c7a4e8b468619397da79f7f31444b4544c45f82}
\pessHexLine{a0e4451dfdcd4245015bb0dc9c8136b9f7c06e578e03e04f54e1ebefffc630dd20cc85a76e0ba09a36281214dae3eab211a2152093d08bc6505993524ddc590badedc90d2eb697834ea73f7374b5d60dfb3693de68b1329d3b897f7f7dab970204cc7adb3662f21caf6f0f7619e1fa879f3073778debb7083d807a57ea7ddba45e65fffe611d74004adf4ae507f81ad43e93e7ba000cf15fc7e1ac0fec3430bb}
\pessHexLine{ab3f7696e890099b573bb15e358dcbb3366aae3fff49f9531b1021f9aaf04406a4b44eec1ed1e71d44c580e8dc94f651e4eaeb004aeb3e11dceff498ad7ea938284b3c7796ee8c764b0ab4ca503f7dafe5d6734a72c641376c453cfbe6fa0016eaaa00c554477f574d1b123af4378bad39945adc6b2d90b8f57a0ccb1a01fc426ce28a32ff6b1b3b32ed88cf3fa8bc51e0bcda64fd7ecc0cea08694d3d069def}
\pessHexLine{c9387e86e5c41d14935bb362573974e1b8adaeb8ed4675d73710fd7345c156f0ae4a386356b7c9d74b5436313620cb023f9059a777bdb7fd089b33ab6f21755133e8dea7c534562db03a43ea8ce8f4a8b3d8f55fff851532e59b60a27b1bba8c4da43c07495857125d1083b84ae86be34bd5a494e846b2e8814a8bcc001ea6efd96418d605797d42cd187885c8a9622d42ba90a5db5905dbd03b21382e4429d0}
\pessHexLine{12a18d4a2e33998a206122cb6be8da4236d5df34003034c9d0efe6d55d961c5d67456d7e8de93582133a28a5833887f9384dd255f04921e5daeba5d855900459c8a337bc54b03a3ac85013cd52028fd68ebc9c06e7dc14998841b016617730b307e216b7f42fbb797c09fb1d99e10182a348a3e8db75198a7614f5e53f842076d074b7a286ced415035474f4d3b218ddfa172fbceed1aac52ceaf77d6d356c46}
\pessHexLine{b77d16aab895de20264f47bbd7b886ee34efb241ff30df14809cea8bcc5701e9ab7b73cf6b5953af70a893e5fbb8814d91b850770d3c59f769a98b38ec1b6d360038dd4d1a9110e86a604e3b464c69797cd132a52034fe306a1cb61bb1acb1ad70760e996f7b33b5a6033addc560d463b8dbc1ede5d44db5aefa77504d1e6b77a3467586c12c5fa3dcb2eb1f7f8ab7d3dffa5308befef1bf5dc6dc11283ad9e8}
\pessHexLine{708ce856b3e7b6bb8377181475b6a6ff8ddc29e1165e9d7e332019fa17035ddd03d13c744c2beb8cb5a21bac0dd86e8ac9842365defa2fa7ff01504b030414000000080000002100a98852c9f10900008423000029000000486973746f726963616c2f496e746567657252756e5265736f75726365734c6f6f6b75702e6c65616ed55acd8fdbc615bfebaf984b0172c5652c194103395b207652a4705aaf778d}
\pessHexLine{06e84210f8315a12a2380a87d4571aa087a048af058a1e7331d0f6d85e7c77eff923f62fe97b6f86c3a1246ab5eef6501bc692336f1edfc7ef7dcd3a9d2f4451b22f53598a228d82ccff555ef25b5e5c55f91597a22a222eaf7810f77a7930e77211449c5d7e717d7d88ae27163c672f449597697efb797a9b96d2bc7e914722869f66e1b3aa14f3a01478a2287854a622bf0af299f5fa59045c355bfdbd2f41}
\pessHexLine{962ccdf96591ce8362c32ed3a528151dfb3ca553b0fcb5286249725e16424cfd66a7d78bf994553928327b2164c946eceefbbfb0bb3ffe997d0546302f2f44ccd9bfff8aef3dc67ecf9e786c2dd9c52f98e3dc8cbdb5f4e7c1828569f96aeae28e9ff1fcb64cfa0397a827fd81c76ec686fe66ec7a7a0b68bcf56844cc6081b18c97ace028c9852d57025c69df71647a9bbf9ab2351b8d88d21ff8034f3f0c5d}
\pessHexLine{f534ec0fdd5eaf4cb828f85cf3992c83ace2cc4994922e73e0ab23a3a70bcfcece175d7fc06a316801a50a3720489ac7151911966f79ce8b204bb7e84fa059a56542ca6d7921506999ce17eca6e1eda9c73111c92a8a80499a206514482e91c7a7cf0e1c4b13737257b79528660f546dc8eefef4960dcf2c773d8e7ae3674cccf96db0a71e39d0a8a8f920519e660719e9ed48e47042232e09961ce54c518b67}
\pessHexLine{ea8cc8b34dcb52a8b9d66a82a78d48847744108f5ff28d65a306f3d7b04b6f77dfbfb531bf1a8d56b21bac0dd39534602d7931672b90bdafa16ac19322c39b50543cc178303e55ac6abcaedaaeb45c8b92926f77bead60ab8ed3c201bfc27aa763b53b8a69d633e65fe1894e901a01bc4359c6275100bee33d1d156e3f44c51abeaba3f0fd70354f03ab11eb81586d0c761caa0817b097cecd6492e7426407d0}
\pessHexLine{fa6a410a3b86c6b5c14b5997a026813bbeea041c8e46a1f4e468245ba84ea0b0a0e45092a284859e65013c5579be897ee457999d699049eef98bac9266b72c2a6e08f0c5f3e7696e11d02143a1832217b95a53329044b61b609b14c207a50de51b12a756a51da2b63143c9a4d4348eae1e58c49c6a347affceed88d3fa5b06c69a651dab0d7095071cb98f645b8a354aa1c2552faba503485eef2059ee2359a1}
\pessHexLine{55aac06cc13a447d77612d0fc15a1d330789cab00e89b33e6d85bfa592a79fdbd15e9b4985fb075aa98e787934e2e5fd11df4a602d3b91ba0f087f4bca5602207b1b0c5a6920ac3177b241c7b4ac53c2ae3d951d4eb0a8b36953a8f224665d80bca038da48f4c5a6b6f785b1bcb17bb132c2aa1818b3a06462769f4b36f77805cd3009b2cc701fffd74e6a24eb7093ed06db3d56da6eb3c25d7d96b1695a80fd}
\pessHexLine{88715904b12a7ef0ee88b00c52c8d13ffe1d7e665e022132cdee7efc07da50256d4c3c13fecd046d3e49a7531fbf37339c3bff5882ed5611083f3681bf4939866cf5d1f939fb254c252c03b273ed429072c90b09a9d763e54a30c9339833780c2ddb1c96823c660037d02b0f32045c1a43862bc100d267e71f5175028fa771502ae86015173b85fcb5694897f4f4168b3b3cfd3a90b3cb202d105eba70d54bba}
\pessHexLine{6a81757a2a7b07d45d55f3baf6fb03bd115a1b0237867aa30c6e29dca6485c63d7f409ecee87bf2171bd21ec8dba2238813f18a1bcfdd01fb83f735ed3cbc5b27e42d3e4aad8ac1987ea55972b073eee359fed37ed49f3c9bef9643f801a13c2bf4fac9a525bd56a003fc0ae2ac25b1e528c5eb3255bab9a73a5bcfabae2aa4923529bccc4b905359ba577908337adb20c7b1bfcf95beafd949b748ac0bc0159}
\pessHexLine{775f61d30dfe0ff455d5c3f28ce58fe199d3f8c938c7ed0f9e1803d4395c2b42921a341eda3488ec301d5a4167750ccfe7902e298351d04528be9832be0ea2124ee29a0464414e2a78102510a5103265924af60d99be8ec89caf4bf6ed4fff643ffd0bccf366b3e0df413168a20c76547c8101a7b00cef56f30887eaddd1de9a8a48d58c49804f93bf5b9d980434ebde5287076c5154a28520249f418cc02084}
\pessHexLine{74a5a2354040e935ea1f45078509b2896453857910dd0fd1d8ceb4ca9574c00503c255ced6b91f676954b329cac8c7b3bb1a12979cfd18d23a2f35c895d434cbfff007b6f6508c0b6d4b3caac455787e49cd52a3a15a45dbbeb4ba230b82480a23865c6469093befdfb1d8ec36733b2c171cafb826297c34019fd5104ff4fbfe29c25f92969dc5a0102b58b8122b7c666fd8ec40506fe1092f9b760a434751b0}
\pessHexLine{67c26d575dd89aba202ac26026c4ac5a3c17106b2092bfd07767f82c3914cf98de484067798e95808a00fac5011680dd3a6be35bfbaa09f43f92b61f68010d046d52c50f59a8a34bb62544d725eb616a450dcbad8b7c5a58b9d11ff590ccb3ef237632794bf1cef4fdf87aef4fff4d4d2d7c996e79ff4ddf32831ff3050e0cc3fd846e5d44181875247405a57ab331b82238054cce2e66c1f47da705565763cd}
\pessHexLine{0a5a6d8addab016cf4609c8e4adb7a4ea5ebe229bd958e087b02a8b40914d4d54cfcfe9d8782790aef98b1950041acafb54f73fac12abe735149bebf4f6cca5e3b37c44d7f47976f48b6251722adc90d5351e574b14129f328c670306a2cbc753507aae18683e2d7d17650c6a02dc819eae7b0afe469d7bd98acf890f839d9948ee5a55d2da933aa076b9d467e6e85d4d333613daf4f09b0a74dc7643ce07478}
\pessHexLine{c96d422d41d1b7a637a3e05eb5874d9d98b69e7d9b6fdda42b3e82f80c6d3eeb87f1217cf1a08888fe08400e224a9fdc870e8917689626db1ce0498461cd50511ee6ca1c3bff0de19dec8e9377590808e449cfbe7d68ddc1d451cedad3ad615fa71a237ad496e838ee99f3d496cc8291f5cb8627bb02af374ccdef5112e4b7bc6e6b0eeaae7b396a8a36388dab93781dd13491e366a319c22b8f4d3c9654ed09}
\pessHexLine{1c3bc2dd117cf7e4da4bd627cdee4975d0f01a85647aeaa2888a5afcc6923634303e9d35a55ed787713d9768b1fdd6cb355eaaaa262bd69c5a69b165dae34e84bcd0ef0e5d4860145d9386a9f2942ecd13b47dd06cd2b7ecbdb0997fea62f2354c14f4a96fe72abd7dc76e7ec37f8717cdf3f1bd891162865d167c11143c86698acd75232d4bbe30c79c6b78c3c099bb2e9c89a0ba15f85bd6ceac7abc86a653}
\pessHexLine{16523224bd901b5e2e10c74feb1dbc2930f7eabae0aaea1303a4637d1dcd949878d4bd2f69d7b777d48b9a1e94a97b0835850d5b77d441fdcba44735ec09c66b4a90f16da34f08acc5fa9af40e7d55035db6c7756977b9c80aa46a71d93f7168f0b185f0341bccf7d624d48c79ba2a340ed20b8d5fdae5c3b4fd9e95a63c23b3753feab56f773c3bff04528ac86be715dc18eb89ccbe3321a7aad9f3ffd3a776}
\pessHexLine{d331189e8569f995ca2ef531d6671f9fd52f75eae9dfd3a61c6b4d3e69f7fe548c2d0f93314392d394e1a6b2ebe6ac15b287547d480077f75a3b6a1fefb89a3a6a2aa9acab8b0a8140c780a5adb6a7d2571d18b34ae2f5bcdd8d76b48cdda165428a2e4e9a5265ff168383593bffd7cc7f00504b0304140000000800000021005dad94d8b00a0000c41e00002b000000486973746f726963616c2f496e746567}
\pessHexLine{657252756e5265736f75726365734f726967696e616c2e6c65616ee559cb721bc715dde32b6e569e11a1b1c85436926807d4a36c8ab615518e4a54d1538d410333c6bcd033430096559585cba5ec52a94ab24a79e345f205c93af9137e49ceedee798100493b55d9840b62a61fb7efe3dc574f94e4992ae993a82833150522f63e4d4b3993ea4595be904556a940162f9508e460f0e1dd5fd049342da90c2561}
\pessHexLine{7d9ecb094d645a48922b19546594a5985359350bf51a509c45a988294af3aaa4b1126980195994c381999f48051a73b9a6a948a2783d24914ef4de5c4c26984ab249150b85e9381e8b60eed1dd0f07a948649183277afee4f4741bc7832c9729d989d35255415929590ffc362aa2712c9fea2337065f4593322ceac14fa498c4512a8faac94c967daa09587a1e8bfe0098d8dcfb3254b208b378428f59574751}
\pessHexLine{6a1e46f10c0a2ac3e4442c0de5fef04b914bfa4d25d2b24abe4ca369a692d32cbe906a50c8d2cf72adee44ac708e2ac7529405edffea1eff0d3a1a3acea2b41c5c08150948476f5fd319dda797eb5cbea3374f3187277a7dde3e9fe1f9b10ca209af7fb2d073ddf7b3f3c16022a7b494620e9edfe6200709c8f9c270f4da7d476fe71463f8f2bb3fbd23e7184f9a0b7a4d39cd5d72c23986e697bfff31767b73}
\pessHexLine{d8733820bafce16fc79ec6dcf0d89b466954f2432c96f8afaa14ffb3aa04a0865328bba4c38f708637ce2a468eeb95405941e1fcf287bf3364efd273a85faa0b096801a7007a94cec8502010a5650831b2144860dca572494106af48655a7e50d03253738a8ac158f2b600a79472e2d19705c00993e83d63011708f89f466f46b9cabe96817114ed2077357db35b190c67291f5395da2cacd06c6cd874ae6ab4}
\pessHexLine{afa67b50138dd7d09492508f6485d54b87513a95ead3b428e16b72986b1dadb58ed6c37beef0635f8ff83c124b5f4d63d61391c873300875f872e167535fae720880091caa329af2614b06c20670bd44e4763170d1174a8cc74a5ed05465891667ab5c878ddcf9808342a6644286e04e6ced46d60c23f55abafcfe8f58f8571c02ee897ecdec5aca3ed5c8228d2c721a2ccd184d8adf5c6fdf3dcceb2db346eb}
\pessHexLine{b1640278ab69604cae04d638d7e9c79ee4d3ccf58a759218a46ad69c204b676aa466868fe48ad8cc58d270e252ed02ee600b90f2acf8e9ba337c4c37f5675fce5a049e91039998724e5397e6d7aaa505e80e8f6e5d78dad5fbb07d3ed0a0b50e7e2bb0ce6e01d6e1f548ae0d7a5ceb5cdb6565f131a5950bcd6749545e8995513ac855742180ac1acdf84d6b0cc009165bdce05ae03a4cc0287ce1b6703ca4fc}
\pessHexLine{2a778928916257b484547a33d1b70488489e5cb49bbfa5224ba4890c90c8bc187fd4c62ca2243741f14deb36439b23bca24a6c021a5ade8648d77e52c5bc04e949afe0a109e2ad8ac6c3cbefff6067b0c8c7ec907f455164016b5b21b86e8332537f9c31981737a599d1956070d41959505cabb31eeaa9959cf95edc8a1fc4608dcba12eae472dae9bb1a3fe183b38d388d209531e6dc416eb3847ed70a5b15f}
\pessHexLine{0e2bd7752d0daea5305481fb91711afaf75fb0473fba5d9c6018b29ba449d6f4cec8384e85e0e5edb738e81adc9a7bd85b7be00efa68719ca37afa40bb646ff55e6f566f6e9ddddf4843ece92c167bf2c7be71e27ffd63b71f773df916bedc713006dac86bddb8876466834d73db18001c705ca67dfd0c73c91572ba9940b64795016bd46ad9a96dcdc01b2d7e386c9dc907edc21ed32a9d170bcbaed9724e55}
\pessHexLine{c1a5c751e3bc4679464365a5098482eb1b03525b09c14cedd4d860b5993ad8540d9f65f595c7086b0f1f7c4493769e5f21d04c6c73d2422e2a0933d3db51535a3aab821d16de4f233897f60b1ae9c87625f6d9a4645350514a4e5d97ef7f47abcbf7ef57c5b0f55826b372d9b9375cb931e2232edd8a88897b45104a740f929961cb32d2f83cbcc5329d95e19d79ebf180059a04e6099c5b3bc22c51cc56b1d9}
\pessHexLine{bdae54a6228a2185ebd91ad819afb52e5dbd87ed8a080c325188cd9a514bc008b76a37a05c3511cec15ac7d46aa1410daf5c372be94db83e478ca8cfb4b1bd9dfe5c70d00d021d84f985a32f0c959c23534958dd3402ba7447bf751271f27252ab7a568392399a88a76014652d72fcea04a2a5ee1d47a8c48ea6770ebe1aeb56e82842bb91ba6dc956d3842b77c9e2796fdfbdd39c981eea7af87916af53e44f}
\pessHexLine{f49bf2020de226e1b6c285efe758ecf3b2f3075dc8d634b5b49d6cb205a1586aa0d272e62c1b809af79053c9b286069a9346030697e1d8cc23777945f48decae68128d4f8eedfe746c4137a883438a8d0cf4460bae09da8e5686d9ca6b084c84e31657b564a8d4f907ed74a8cf80a90a0c76f76cad04d139cf2cf9b7699329112708c918bb4da1a1a5679f2bb312b6107bfb0f0fbe4afb3e568bf52a5345f948}
\pessHexLine{18d19e8b48b12cf5e4091f57cb2c5c2bde4db6767b15246fc57b97e2a9f5630f40a46dea75d2fb87da4c3ad649c16930803c8fd08ea1364329c64c863c1420b0bcb7970dcc62c7704c29b86225c399258dd416c6434e603c63a8f805a232626f4061d0ae0cc7bd1522f5c72cac2028babff29817360085308c492f9b3e053700029bdcadbdddcc1984fabcc4f4100c8530ae5b5f8e09553ae50b0703d0072674}
\pessHexLine{bb0d99707cbba5750dac1b0abfed7234ab5e13f69d569dda1a5d05b2317a31cbd9096aab2c231d8859797440e9469794b1be59632b31612d38491b79301455059a29782ab7546c4aa3723c3a66d6d719118b90bd1fd419cef6ad27d972f4b3fcc60979cf2f0f70ae7ee340a32f87b44f3c6b43ae857cce0c25d0908187b3442eca967e36e7f794c2c26d2b4efa5c9e49e4fddc834abc05ef0428cd9b497c17d2}
\pessHexLine{4be507a6c6e24d9c880fe933738ff685bd91fb4c14f3c25b660ab2d7a474fa8974e5975be02185ddbffceec7a634e50b1a10f44a66d619c75930274e981692f53265974d5496ef5866a38a65eb48df0c726df42a2a53590099f1de9eb230bcba2ace96e045b5ac5b5bc7f5097a8401d11941d4b19c18e2f58c4bcf5a3c6de9a6f54564933e164d0259f51288e1142431b8ea64118d00deb400385a15700c9fd8}
\pessHexLine{32479832473c5cf4636e9b4ccc5da366c4e693050ed911abb27129805213abc2b10d56bd4bcafa9ad433c2a14b4b104f232e5c0c696241c036986cddbe1ba40c333a0a5b22bc6ba1f3e88dc145e7381b54b6d593cce3cfcd5a3659dfca039d13b6a07673ed79dad9e8d9b55668d25bb38129eefd8c4cf7ffe8f63afc7e0dbd422476423ab48ceac4c6f47d348528577d4dc4f3aee07931f48740a545f556f930}
\pessHexLine{5d054075ce0de9ea260189fa6ab4af5358ac661800e7c3ba91206df5a78309395aaacb3fff931a07c859f0decca2fb06367b2ad1f160bbe76b413cb3e885f6fffa7444418dbf8d407052f715e0b99102546e38c168ac7f42abb35631db8e34dc5da91598a41decd7b5dc9fa004303fd3b2531cd8c2209bfad8a727fb81ce697a1dcc7339b0bb5080339b8f00a795be6bd037fc429b1939e46efd454a5fb28892}
\pessHexLine{74891694157c37174a24b294aaf0e8c985546bcab0590dec1700ca72a984ee17c732ced259c1f7fe573f8c950ad1a020fd614cd285f9c6c4e55eb1eb2b8085f27f17ffda10c7a9d2a499eb82e2f0c63078ab06a0375947c9a6ecfcc951d2668f1dc407f6ae02bffa62066cdb6ebb1eae278ab687efe496aeac464f4dd4b51bdbcebfd34869917a48eea01811cb1d5cd96deae5faf660c30fbe415ce74ac5dfda}
\pessHexLine{c1d57078dc368aff8b4eee7a43deda8cdce2f601ad957ecfc464df7c86dad4ce966b157d81b1f35bef7f00504b0304140000000800000021001af3b9dc950500008710000027000000486973746f726963616c2f496e746567657252756e5265736f7572636573526561642e6c65616eb557dd6edc4418bdf7537c5cb14e1cb7bb526f36a452d31615a9a25153a912d1b21adb93f524b6c79a1967130a770889}
\pessHexLine{5b24c40bf0025c710ff73c449f843333b6d7bb714b0b448a62cfdf3767ce77e6ec6751d652197a26b4914aa4ac88bfa80c5f71f5b2a95e722d1b95727ddc642b6e82e0dec127f48852a90dcfe85c5cf3ecc0b0a4e094f154665cc5f458369511d58a4cce2911868c62575c6956102b64c54996c2683b1a544dc9dd8e5433a539b173c315359562d52522c4f40a21dc90a28417728d8d2b8d459a384b73b4a4ca}
\pessHexLine{44c50cff540775c18093589591e6054f2dc035c6c94820cf11c20ea5b2ac1b8379164382b5ea86ae58d1701215597435d33aa6837b41c5b04f8d9874f2f4f4748c9340d6bceacffb44ac6cccaef9b4021f9686aee3516364c98cb42b94023e21ab9738e8a0f92845d4366cbbdf33ceb24254fc4489d2623d1157d2f879f444b855e87e8d73b6eb748a4746c762f5a2e60afb296db3764080dd142622c54b262a}
\pessHexLine{8b4c1bc55919512db570810a5a73b1ca31c953e5b8ce0e1c8bf877e978c9f87937446ffefa8de6f4eaa6e6dfe1f91c0a22f4bcfde127ff7e2c65e15a93b7dfff4c7ffe32e845037d61fb0c88bea5e57c9ee92899cf134d470fd145547003bc58333feaf7cc9037ed4627133b164fe329edd3449c5362555551db3b8b67c40bc8ea7e186dfaa6d16c6f33218cdcfb6cff41e831446e7384be8fb7681ae22f0810}
\pessHexLine{5582b60ec2d20b6678f80950f5048434b9ee9bf6b421cd3de0c119ae7508dc47ae1f23db2a8afd0e08131b7669e7c705af5626c749d09729596ffaa2d9d72313bba7a52eb9c136a2ca1aa717bbfb8a57104721beb13a00d8b530b923a012853dbf16654d672ddc680cdcc24db73388d98822ef929632cdf520e84787ed0327b49102ed2c16f9e8faa896eba56ed234fa92999865d91237be748db2295c63713b}
\pessHexLine{a156dcff433e67f4f6c75fe9c15e9f85fde9bfa3bfa7f0b3c387a4ce8bffccf518ad94c3972d3e844bf4a15f20abe26643b23d717b94a5edeb79b40c2f0e61e57cc5026709cea69d0fd19b1264e156f79e30f1ff4fac43531986230ee15aad4b748670b68896ee32e265eaef67e63dc21aedc022b0f7b645d8df1d7dcb410610f167177947f0b96cdbd3f9dcdb43e43a66fbad410c7dc005ea5ca03fec4033bb}
\pessHexLine{0786821ce6310d6da3b2d39c31b403c77659df5fb29a469de29f55e6f6dfd5d996b4b25e5a43296ce0455bf6672f608fd00b05e89c4a16bb4cf9eb75174475370eade74ea618da9f7de4051ca5c65f9fc1e9fb2d1663943988ee42b18112fdc90772743392f6d24db6f51a0ed4389e801ec236dfbe854883d6e0d22e8819da7361dbfbba9d1d3ff58e84dc02819efb9cdc8958873409a4c8953cb67c44f559f9}
\pessHexLine{f2866a25578a952434e9a6ae0b813ac996a42b2d32de158480e62a575fd5268d285c55db163ebeca7d8cf277c0d7d997fc2bae24950bb083ce13c5818667c78856869e1cd4cbf586d553b46832dbf38c5ef84020925ed40ee9a4b3c3ae4002678137b3c6d2d779800512fb7af935d872b8504297c2d6727ecb2456726d1fda5897bc401854a1289e1bb8cc86625bfa5aabb52f51e3fdce0e68488676fdf66ac7}
\pessHexLine{4d9338f3c56faff3895b770517b5b1ae76fc73c3e22d137d3f9743aefc3e8384245821af4fdb537b44215d7837f5f3ba68987bd1cb7070d736d1a2118a97b231f87888b663593bf03fc37ed6e74a969b248c41da4d89fb951fa878d95642637ced58e95dd0e53d753a1b986a9fe07d4277dbe82cf641cfa473b7fc1d02f5d03f8a1884546b3aeb66b64ee5fc2c7f57e26c3a34eeb6c1f38fdfe112dda4ae5a71}
\pessHexLine{dd8adbcfbba5f0d2ceb7fd39af7b7d7bd0b7f57d3bec58b26e39eb87a6cb276b5374ba144ee425da1fa6f82377ff5093b689bfeeb275b493bdf7df0247b5bcec28ed5b60102e0c6bcdfc2768dbe56e81bc3c247ecd52b3fdf312c741c0f155f9ce8fe9bf01504b0304140000000800000021003474cfeffc0d0000a02900002b000000486973746f726963616c2f496e746567657252756e5265736f75726365}
\pessHexLine{735363686564756c652e6c65616ec55a5f6fdbc8117fd7a7d83e9594189da524579fafbec2b5135c512517d8461b20708815b9127926b90c978aecfb031c8ac3217d6b0bf4f95e0e68fbb5fc493a33bb4b2e29c976fcd00286252e77e7cf6f6667666795e6a5ac6af665aa6a59a511cfc67f286ab114d5e9aa38154aaeaa48a87351e569c1b341ba6bf6392fc5ef57f152d483c1278f7ec54e44a1048bd3a84e}
\pessHexLine{65c1ab6b264b51717c508c1731ab0d45a680de272ae2058be4aaa8159305ab13c1d689ccc400982c71daa3b4285735535122e2552602c6b34caed362c9c47b01d42b51c37f24ac9fdfa72a9d67825d8aeb317bf4c9a0e0b950258f047bf5ecec6c9b8a8301485830f3e64bc1e32c2d8c4a76949482451bb3780d82a9fef0795209056ac49af42b995d17324f4169e09ac62bf19ce76976cd8e65118102426386}
\pessHexLine{02beaaa45c8c4f1af4064ad4a12cf189e5fcea544427a2ac13b6bfb7b7e7be1357a52c4451a784f4b8b602b0c9def4c960108b052e9f8130df9eb203767e5d8ae1f7eccdb1ccf33391a715027a7ac1bc025e9efaece0904d87c5e8f1a0acd2f7bc067b0281751ad7c9312fef20316b484c40c8a137193d1e7ab3d1c41fcefc0ebdf92aba14b5fa088a03c6262343f5d36123cfcc1f7a860730e9f0882bbe56cf}
\pessHexLine{79044e7ba7e62e9b27c3fdbde1e329b172f8bc9d0e1da967462fefd327430ff19ac0049fc0ae4429787d2fc62edb2928a6319bec6be2c07106448d76449b57f93d356a0967e0cb33b489f182c28cad71ac55d08cd638fa04955f9b91731c715537e32f707c7fb81e4edfee4ff6acc8e6e57322339c8d408711bc9afaa3a760a9d17a84d3404533ef19390b18145074c9f8e6bd4a616fe31cef8979074ee0f727}
\pessHexLine{8f9e9ae925804fb3a7fbc0777f34f347f8d543296606c99181776446fd112c66ac1ebe187abf8191c7fea81e7acf872f40547c32a40139200c6fbcc9539885523c1b3572be233da696132a4b9f44b081e01c083ef9d42cb9c425ae93821b8e26e409a4f5089519890220bc1cbe1b79de53a47e39425f23589ffa34008820d093cffcc1a080a82273889a1c0321ed028c2f4e143a60373ffef3cdeb0bed1bde6b}
\pessHexLine{74e28ec77ac64d5efbc3d6db5e0f06109f6525725602ad50bc0752e465400dfc8c10ecb11ad3a4e2d02b76f2285c1e84effc1a4829c838ec4d8f5ce052089a65818360d07a69601d3bd0ac2e064d6cb08ae0c2309785444572766295f1921cbee6377ffda59112c6e63076d219d34a2b9e979950c7522c164cd381593dbb7ace2aa3e3aa58608cee2cefe484b15606775c779c34eb307036a7551b382c23592c}
\pessHexLine{abd670809f0ac12b5ab379570abece20afd333e9e325e823576a9c8962097c50993e0ef056adf2b14abf11bdf71a13b4549deabc5fc06c9ab4c3011a40120e1b3da1cd0b4502080a7f8bda91c4c3008c99f9f729540c85ef8feb8a0387246be17439275c2533a95487738b0b83c409432cc1dae5113b627acf44894ca162c0aa02d9d46bc916ab2c63ef565862d450f1a8313be7971869a17e490be086158d58}
\pessHexLine{e69083995c20de5882b09438433286711183924c95595ad7b8124903f315ac5c8b7499d42c432ba4452d8965c9ab5a5111a3ea6a05132bc18eaadcb59d5ed73120d44fa212a0d9da1d8667d97b26416068ad4623a90e0d295c98d6495ad01bd701bac8c3bc1868f102703a60158fd395ea2d689e606ec99502fd0fd89c67b8263e17200888e8f597fa8710bf50fe844acd6b58e335bedfd445e39c5f0a5c2fb7}
\pessHexLine{916845d37cfdf122e3f52be03cd605ecb57673da3fb8353506fed6e00951e6ab52b16f0deadfb36f3751ff9e79300d06d03e8531a7f2f58a36031fa367ef5206088c411afc7094d2a38d62f8d828870f5a419b9e903e8e268d966d218e4a1c33319e8c27f47f0affa7f47d0adf75fef316e0cb2a394e04049398941a23365a289f1d3740b290097f3c6d230b4c09e750c8c70f424a73cf04b99d1edb117ce629}
\pessHexLine{d1b3936e8d41c674c8105f3b6906ea15d79b9b008428261645d781f185b42f64efc589b3c20a744bd17546f5f5dbde76bab51c78a0f73cc46370b8a2100c27883598fc4c50bc526c51c95c3b10587e0c89bd89d8da7009803c6ba0b4ef084e0ab747d592fcc05a16f95214d2491413be2ce058f4c69914f2128e50f105e36098449718cecc24985d7cce642e96dc0a23b530f27f2f8cdc14e62413a666d89005}
\pessHexLine{92d2862ce03c3d41aab591005eb9ec95a2d73a7d792f794d4e8719937683b65deb922080b363300f91984dfec45d8539625e7308fd373fff3b59dffce5872039a7ff15fcbff9f93f465ef2bf10b2131cade134af7abe17ee7239ed3a16993521733c5eeb5cd11c4190093137927920ab49ecbae8b1533f3749dcb714cf0dc573a2e81e5688e6f9569a6d81a5a96f29a3361855c4a86ae30ed4f5c4a27258a049}
\pessHexLine{781ca345f0a3a2044f1b65da105a03050d02d14223757070ed3acecb8ae1735687501d84a55c874a640b6b41c0d392ad21de10d98ccf45a62b2f7d9aeb504762f92a4309f507545aa14b0703910d48ba482efac179230ca382c699d0756f7efa5be3cfe4b748aba10f318ce837b12c94509eea2c52dc92acc8e17495522d9a28b448298e775258b896d565cf418f9dc4df4b703eb371fb651389b74c6b1c41e3}
\pessHexLine{d3ebfee80a9d408b00ebcde54d31db1f77724794f06229400c345eef7cf1d1f48667a30982ef609f60129d00f133eb0a5075a12b805f811784b4476211a5b168d42d2258f312d65c0ecf36222bdfe252dae9cfacd1bbd1f21262650178f10a2c69c6605e90f020511796672697e8b00758f9bf044de5726aaa513804f785e0cda6e96d12a8990f0ef1988c58b5f3b16b8635a95b09207143b88d11f67d1bdd6d}
\pessHexLine{102facdac84ac367d42696be8b23f1eb27a32e64a0822ada297a2b1c80b608fbf4ad3efbfb8ede7a9b215788328028a408001288e9a810da3ca5531a37385ba610976574c1560acf23dbe2c1148cee249a6328f56ce3f4d9958856d46d44a3e02ab93008888a5c88a46f0ca9d3f22edfa5306a60772575a2879612e6371b5ec7b98f285a5f52d18acc0c28f768a8747c5dc30b0c75d4758cb9484586a6027aad}
\pessHexLine{ab6aa23b741e3d25ad37043028f43c2de769b1c55f0c5f6f97f1fc9642091e8208c2be7fb253a6c9672494d7d1de8265a5ba17094b817df7850396a5a36dbcdbf11a012052691d4c44f43e0660b2e54bb2e51dd286c4a31f8f10f4c0e0766132432479a5846e917b7774244d5bd17b402b92f553f6d0db779fbaac9aaee5aeb5deb63e6cf3de3664fd616ba45bb899a6a8e1b6c9ab698e76dbf47d7c7c948448}
\pessHexLine{6077d3bbb373ea9674d4446d32538c99e9be475d34b736e296ad8d441c77d583dbd2da463ec34e2d65e84014ab5c7f2bd3f7b2d65fa99dabbf521bc9742bb520c1e505d16bda529a6faf88443531e699922f14efda2acbce04f990149645dd8badb3a6876407729e651415dd01e792eb4ffa2acddc557507ff8c4655a66b9665d8b4c2b7d8f3c28e17c7eb3abcd0e378f64df355fec8c47961b3062ca1eb3eba}
\pessHexLine{dffbb51acc41a52819b3a3c236c5aa15de7941a8a86549b40a267895a59a0d83d3311c722aa86a44a66fbdb055861d1b73074875d81f51a0b623e161ec7a0eac21d1fff40fdbebc5faa29635f0e4a3c96fa76f31c3ea8e85d7f6d5280ca60b9620b1c753f0225240676b1cc78a8a3004ad9b17e64a427701f09cce809bb74e8b1852b6bcc4e7a209717af2151d0c5fc87895f1ea2b730ffa82ab4b35866a3656}
\pessHexLine{ac1ce3ede63b487c8050ca0ebf605e39b6ad96f4e0e6c75f7c4befcd2b700a11eb92b4a4ef48df50d04e07470408ab0b6d66ee8f73d85f483942ca74f6948be7f068580ccc8a37176df3c7201ec6690e9ca8f3fa10cc75b0dc301f62d629142057b29b0fff323ade7cf80174baf9f061ebc260471f1b09ec6c62f73bf47dcab67d0a9f85b8aad186875fe8c6417372d72f947df17f7604e7649f05c9bb200c2a}
\pessHexLine{119b33fd560ef07a15c1010ac2da22bdba0f0b66e429a54aeb140b0e7a5ce8d3605b293947261d72ec4dbc7150d78b8a464700c34b3273d82dd1a2501abc83cd1fdb3a18e42c046a68ca8be077212868de4280aa24cbf445810308044a70c4ecf0d67d8212d346c8451e62c902d6817803a1bf21a7eb638417f2cd469741fb95393df841329e5ac9c84b1a17d9d0c196487a7786b657b5453538a826eb0d6347}
\pessHexLine{411205a0a3b174a304ec71127fcb8a3c08cd6cc354952202f78c5812b9768ce69d39bc08a9354b7eedcc6d80f1dc461a461493c5f0be25f7efc4ac71b2687ed75c0d8d4196601c0cf87c5e89f7ecccfc8e24c69fad3c2c48d195696a66df1eac7ca44582d3dcee9598b76b2dfeee24f5dbb58c7da57fe4e1e99ef95d0bed5d16e6cd12d33024cacb94bed615de534191015fe6ab1a10f846543260eb240533d8}
\pessHexLine{5fd4e8ec4d73075075574b9887a6b5bd3fa644bd82c03a97e08bce9d58f7f73d788d02b5b492e6073efae7381bd72bf6973d71f792e5def6f034eb83be6909126dad9b0f7f6769401f5f07009f5e91b2af75aed3b70404df09db736e34b22ca4fbe75037c7d307398cce69b70ba933870b04ed22bd886e92b7deaab321bbe51ae3c8b4f6775c799859a7386bc7b56cb7210c456d90406856263a6cc9f928b52d}
\pessHexLine{c9d18beebf4f0eec11f37e46f20995d3e19153bf7733dcdc484912633b8ba20fac0e21fc6177421ba64db3b76e2a7d00e5990d6a21f1475943ab60ffbedb0fd851a74f638b7a980dfb87faf9d8ad5fe5cd7b1dc8bf366751cd520108d86d6ee0a0ebd966c2770c6f4b31cce9388bc700dcd2185543679682c8c8d6edbcf6b66e0d398c25f346b1c38d9b7b8bb28ea42e00e1ce9e5f48805070a7cb7fe2819037}
\pessHexLine{206e81f0561f09acb937f063ba3409493bf4ba746055b99de4d003927e5f392d98fec14a33618792b8291a66a1a1a41b72e60732179f770e89a7c11136e9a2900e6802f0dff9b3c4ff02504b030414000000080000002100ec905e51080b0000992200002b000000486973746f726963616c2f496e746567657252756e5265736f75726365735465726d696e616c2e6c65616eb55a4f8fdbc615bfeb538c2f01}
\pessHexLine{b9a2e94aa903745da5f06e1d2448dd2e6c033d2c0462248d4476f94721a95d6993023d14817b2b8a163de692437bcca9f7f69e0fb19fa4bff766861c4ad4669dba30202e67debc797f7ff3ded049b62eca5a7c9a547551267399869fe5b55aa9f2d5267fa5aa6253ce55f522bf5669b15683c193c78fc47951d56a21aa5ace52252a2c4ff2952896625daa7991ad373cbb9955aac623ab84cc17428ac5669d62}
\pessHexLine{835a3daee4520dd22457b214d55ce6a1786d98d07259aa4a1479ba138996445ca99d6642c439d3c56a7e55893a5642ceeb8d4c07b3a4ae48864c56575528de60a654f5a6cc21cb5a26a590ab5281f14d52c7bc6ea1f24a09b55dab32c9545e87e2f193412e3355ade55c898b17af5ff799620033e4c24c7caae482f4b8000b59eef687cf640d412b71915c17f5f33956e36f890dcf92b28e177227c036596cd4}
\pessHexLine{27324bd29d664d1b5f9445b1b4bb0f0672362bd5b57891d7d8e37422eefef8adf8cfdfc54ba83a182cd452289ef16e2a712a7e054f82e26fbef0b67825221fcf66b1b726693e573b01f26db0f5358b055c57c239075cccdfc447dc7dfd17fda6b94106900c84f84a5c4ec5e463e15d4e8391cf03dbd3d36d8531bc08912212e044da1e0161f76ea6e0f09ae61a1968b6e269cff3b0301c9d42671fc29e9e1271}
\pessHexLine{380a68743ce497f1107b0ee0d3a25459c324ba96e946f518a5725522fdbceebe7e3812133cc34cae85a74d7b53f924e06c07a1927cb199d749918346fcfcd9c7a24ab27524d3545c5a4601af0aaca503adb49668da23ea4d515e3d40526d917d69c7e2ee4fdfd2ea3055f9aa8e8763ff64dbbc8cfae5a634603fe5494a9e231d5af9a73c352f72ec40d4496c3d19cb6b25e2b8f5a496bd7127f3e1e46d8d412a}
\pessHexLine{187122e219fc5ad661b649a36a339f4f9f8922532ba9a390f3faf9e277c8c0bcb6daeb60a3d8fbcd9ae5f738184d06f87b61889f4807635ee4ca86a33c3d9db911992c850c4793197c0d6fe43ca683b10204907aea0bc0ca19a18a848967e1d8d06025917417eaa5b9da721c77b5f07863bfa1f4880c11cc5cc6437e1bc3698640a58025af825184879d03ecec5b5a4344248377dbd66e6a767313469a150f4e}
\pessHexLine{181d867bbb1de48baff3c8930d89033cbec9b307c566b94cdb7894dd789ccb4a55cea28365cdc299d835de17d835d24be32b68e742a29cb86f33cef0961aa1010a1e6d1cdae67fc72681d5dca04113500738d05966c0002976607f4e048ccc8a4dbec0b9068ab77f4086debd7d0b1304db706cd20c80101f71948318f1f0c31f8d141da6d31fe39e237c8ef84be34e4e2282bbb7dc4036116f8991b5c61686d9}
\pessHexLine{19b6f176eafb9da592b533a4b221ed1275135f7ba29bfd0ebe759d7d3fc809598b13cb0265501d254b7d7838e037db51d07912aa9f5a5feb53315930188ce036209639b16b5566492ed3871c71f70127f618987358def41ec30c8ba8d028e4265cab510918d2d06fe1577a31c2834338322bb6bb4350d25c98c4dbe2580f68c1786886c7438c8d1d68b22abe2334359671ce738ff6788dfaf15e1ce23040119a}
\pessHexLine{a186a541f62a702dca54b952a4b9f0529ac0324421878b053cbd7749633a3c77149dd67b9daa0b7e74df773e98555a080cf93abe23f34f4319b1a7e09326faac8e81d52be8163e41c74d51b1a9519707775fffd96837159b0a95340bbd7702402286f356651287c2f2883e724f9f19c0bfc7890fab723c089134d8066863646b70ad29738e7adba0dbd313afc1b6302d5674e80dc7276d99f4d405bf7113024e}
\pessHexLine{221c168607c9e0fd4036e8351c56d8095a51c0eb3d27cdee7a6f035d20d873e5d472a8340b932d7d5cbae24466c291a62e25b035e5c285795e298553fbb6451c2fa6975b185eef43f071eb9e2ce2a62b775b17a2b3c95af92ee8cd58d26827c5a59eec8d4e139226e96cf4456bcb87d570aad00cc105de340ff20c90ba0c61c1f89669ca1b6c161737b4747258cd2fcbe2a0570843066a62cc2c8a592d935cdc}
\pessHexLine{7df38f6d106f0364e1dd37ff6c61015b82296f6957a82dda51a12398ce276b65e9e26a5b3257767e7600ac4c14f181d5faaf41a80364b53cad674c84927707da169860ed66e6bdb203730ccc6399af544f6f31fce100074d1fc8db448cc03e47372c4b2a01f8e45a6ed2f493244faaf8100ecef0fa4b6acd2f5260b58184aba618a2faeb2cd4b7153b41904f8757468d36c6952c818da8cd01e94dddc2a5f496}
\pessHexLine{c1d8337fdbae803a041a7721846d8022e10d1a75bc9d85fadd70a5dfb18f877b4cb5fa1c3ba8de592b0d6d8ea1c0f14c5c09654eb3a51ea5a1ee79a6dce3cc295abbc6b16dab394cda7d02cd388855d03d7ca7bdea36905eec297c8ed70b59a26d019b4a3085a3b2568fe43a0f97a9acc92cf7eb8f4d8643e2d12ed0e6e028b35d0e40df1b9f5cf90ee0db850eec338903f9bd9620d4e5520dcf7fff4b2c1a22}
\pessHexLine{dbb0f230173a95cdee366c1cb58ec48f03640ceb13baaf02dca805603b5a20b51ecec6a46f7b1450e2414946b3d474a966af6205ab774f467d6036767360bd5b7350494b0491fa22c233aa6f0a8bd9662aca8abc88ca641573033a818ccdfe72bd0613efa01cd06e85117f1199f389c961dc150ae95569df1260776151b50bcf32888238a9f7d17999a4d8eda5c1e8c365bb20de39a8ae8b642ef7a020414573}
\pessHexLine{a470143446c4d2340ed2c2ac3b37bec112426b5db5c5ae01c5251f6701af4226310a6a077c56892fbfff0e2e79b35babdfebf468efd930437f9f1545ea5e73fc24b0176e75b969ee38f2e1281091b9e5e0c8c4b94a02363b5143f74c781846e94dbf7c13406ba3800b4d6f29d38a1936d96e171b687385f5f29e26f5fbef9af4edec0b5c9a90b450e8af6dfc4df29eae33172b95ab12a7e82dc596db84de2ac4}
\pessHexLine{00046d1acb06c92eed6eba1ba5b60b8cb815bd8f3a48e2698fb21c9cff83ae63a454dedb52bfab72f6f6a35fa1637db56b8c6e736e48a443637218ac51910c9e3c7e2c9e0bc21dbe4c17b22c25cab7cd9a3e141013224e954086cd80ed71b2c6f90963805e5d2be0b7aee6c4baa8124e28ba58a780cf24257cd6dad1b99e06e6d2e7020f4f911d76a67cbb4f6d575817cf491e6a20f59a709327d7a14e75dda9}
\pessHexLine{249a9fc8f876002b2f9310c13b7de407c27612c30f4fb2a17b869370f6f4ee17d163f933b1d547f0de5dff4bfeee6075ae88aeef7c211ec1fd4bf555c24ad52f52953d8a8cc253533a11749e53b9755864dc1a61db06bf6dfccd965c83bcdae4e1057d12717aa97d83a71ddc68ebcadba6072a8f52d0999400df60a60f3e10a57b53cacdd355f73b8066a9e7ea83b97133c7f732dd9b592ced90cc0bfd2121a5}
\pessHexLine{4f0374af70859f9a7e780d9e4fededef233dc2227aa01b4d26201cf907d7c1c48f3dbf6f8446e65e0a7b61646e722b002e40d70f48c461456285ce6daeb9aca6491a7486ac2a9d7ab3098263f5664f28988aaa8d1f322f81f27e68cc9bd92680dbfb4fc9dde0c8a277ab71f79a74d6691abb64ed7782cb569aa0578aa07bf804b10ce259d0a66a608cdcfba1e5f0c2d514749d8f36bd56edbfa9e8cbaf4383ea}
\pessHexLine{6a6af453e7a661f451f78249baa9b3dfb9ddb63706b3fbe9c67ba56b23c95ee9cadf079a2bd9b6fc8947413c36350c5518a1cc1754f9d029dd543e6de99832a0797bf5006a1dc2c378e410eeee23740adf79cf67249b5b4cb0e8257038f45dd8baa0d0f5b783c153e7f2f5487d6ff116bd005b15edf4fbe956d91fbdbddd5e387553be95e37d77991d1d9d4673727f9b19ce50d51c1e2d163ffcdefecadd8bbf}
\pessHexLine{469964ddefa1837d909b1e33c6ffbb07dd8f80f7dc860229f6e7463febe24595d1d725be57ee76de5ae97392c0d2f2a51cdb55dbe5012d7427ea2c91314f9f741ff9f6030cf70cfbb849898ec58b635e6fbff82a84cfd1ff67f15f504b03041400000008000000210085b61380a50b0000bf22000028000000486973746f726963616c2f496e746567657252756e5265736f757263657354726163652e6c6561}
\pessHexLine{6ed55acd6e1cc711beef53746eb3d2686cf2c8847624ca861c1b3621d1300c8159f4cef472da9c9d1975cf70b9940de46018f12d0810e4e88b0fce13e49ebc099f245f55f5fcec724951b1632016acede9aeaeaaaeaaaebf965dd6956bd433eb9bcad95417c9476563ce8c7bde96cf8daf5a971aff22cd4dd616663279e7d16fd4496ed4c296b6312a33a5378f1a6775a11a5d1baf32672f8c9a574dae1ac001}
\pessHexLine{e7992db15ab54ddd362a031d67e76d63ab72a2cb2c006580716baca6b480e13b8d714bd9581ba76956a5550bd65ca23e2f5b6f32e50c5081a4766602bca976196657b9299556e0383dc767adad53d61370eb4a9325ead13b93522f8daf756ad4f1072f5eec3af104644bf5948ef7c486c1e3e20cc769f2e5277ab535f3dc7c6598f5adf913c844501dbb6aaee7b6c0f96d7a54958dab0a1508f31e50efbe9f19}
\pessHexLine{9d15b6344fdaeccc34dbb30c2d48b7564e72677c5e15d90d44ba813cbc02dd148210140a87b5596b3ed44b5bacd5b1bda89ac729ceee2793cc2c58bcebe7c0a05e3f535faa0375b2aecd372af28da9f1f54c5d7ff757f559cda7fe52fdfbefeafadbbf4dd5c144e1bfd70e10f8fe8681480a8077bb7600fc6bf56e3c5387efa9a8ac4a13bf3be5b9d9c3bd38cae346db628a45465b401a65b55207878ab9c879}
\pessHexLine{7649a7a3f9644fad20759efc5af96a69d415e395614c20fbd3b04cb43abc01b3b96c08f5707026421c04a88840923d41f4903f806f021bae9c59cac6d9aa72e76f25b2e86311967016198dd360e2cf7f52791cf6e6d364fffafb1f3f9e8e241b35442088b6137cb4cd3c362aec54eec1c774b6f91a60b6cc5ab156d709ec6b75655c45c2f27659ab973d9a535ef46d9a02d8e69dc4aa39c452aaeb1f7e828aae}
\pessHexLine{7ff807e16e7825d7b8ff9abef920f93039a749a01038a65395b0bc8158fca96e12a2355bb6c5a980d5856dd4ef7efb9eca861df409959ee96dd92fb51377b321ff971fdab25993a04e87f197183f35a9cdf4bc301fbcc21ad3db98034c448aa30bff6cfa463d06d574ba58ea9a3646e4186950939aa205ee79c3567953557bb0f4606abcc8db039a5ab6e662d0c128f6a653a8e53e7a65b4baae21bd42af66e6}
\pessHexLine{d5ac5acccc650db7c54b963c925af0d8ad480c5b1e2f011f61c3e9a0c097e170f1a0c3ba75c34c3ff8c2d8b3bc89099120898322a0efe5ac6259de626bbf10d731b11ac63322228c6dccbcf9d469559e39b5c763e8835c869878aa3d3c2ca2d9c1483d37fcd17ac7158b733392cb0c147c20b6eda576de99dc9c763603095c7ff71775a7146c7e3aa138fe88e3b8d1081388a04eaf1148291e3b5d7acb4644b1}
\pessHexLine{4af91ce135837d71a436da8138426dc9c0983517c6ad278eacb85a308c3705e8604f43b7286132b8c388e205ae843f1f627187b58bff083b6995819f8531921978c601d1214521820bbedc1cdb912c38d029d61cd1296075686058d6e7eaf5caabcad3eda57388cb5c213a9ad114eee3113e8fb543460016bde24de2895f9ff7ae96f61c258b4237c7852e13c996d6ea1c57bdf303d156304f8e29f360824961}
\pessHexLine{cab3269f064f81fb3a918873c5685f98a6b1e599679f99ec257b61f502ab380b20525d778bfbb2f8117d1f25cb0a6959eb3f4574ebb68515b3ac9bf5785e318a2bc29f5ce8224c92a532e1234aaec0c553e46b8d4fe6d5e50b5e8a8e2ae724b791e420c9184204a5ea69400445119a1da954326f2d5292000f0ef6893e58ccf0ff8a390a8712f362b9015514ed422616086a53326a151576d17cc073501bcf49}
\pessHexLine{1c245f0996c8596ee439c9d2b83304a839c2f82d0bfbd3ee506cd691eef5a0b30c19967f61afcc54b418445b890c93b412236cc0a95f2f974a0b37e03771d5cabf0464a781d3f793b9259b06a7581b6e794464bfc0d53daa60a52237471987e0497b8540441784e9e0fadb1fa78f0884112326b05a033ac57c757bbc1216440983324e785ebea2fa4158982a26408186c5bd4362a0c25e3092346c50e1b6ebbb}
\pessHexLine{5c0fb9d8e53adedb4ac4549ff1cb258d8ee1aedd13eb9a3cd3eb445c4376c24506ebc590a2a068da73c41e81378ef2b14d8780e8f16bf904499136dd91903952382b574f3e3f0a254a58e951a973007531fdcd6e6276ab2be8966efa827bded6de5bdc796beff253ffb757a8bf3cd17fe9197bd98d70bdf545ec91bcdd85e4749b4440a64ebf872343959b242624aaea8dad4f6944e669ae4bb844d466386cb7}
\pessHexLine{ef0afad677111ff290a5d11ec9604637ef48369edeccfd91c27480a7fd7694b1ab9f6b9e8764e50b57a13858846a4292b4de94a25de6361dac8b0b0d6cee442ac1e7e0e785a69f1d9cd4e1d8ef0855d1e6a0c7b1eaa251691fc037a6768b744394c2be9a859f37aba99705189889126e0523f3b8974249876db9a006c7a6075db445216e76d21f7d1c9466bf52302271937048347cb4982f21f12d96778bde3a}
\pessHexLine{339bd4ce5ec0145517c1b8b3369bc30365ea75d9859ed72b2ea6d48e60f65565096ce51f3eacfca1c085be42d655a75146856a76e874665b72577d7e1ae504945d7fffe378b2a298478db26357558be469dfa44be61a27492108235e363b24f9057a24f2c04cc0c58d88fd07736e6b3d21575912cd826098d331dc525f7e624a81980f10a816138fe0b109133a277435fb1ed7c0e6529f9b20ac99c211abf3e9}
\pessHexLine{cdb80da968c09481d0b40be3149c8e2443be0762de32b4313f439c38da70b530141eef63fcb0f7079bf980687794106cf3a64cd7d6d16ef9a14e7100553ed8ffe358b2bd33f0ed1cdae9d062c25c6207ed0c8675fdc34f2b1f573e8609c6a2b538cfe2ea3c36d4d9817ef2b9548ccfb9e37a61a436a3ce4cacc48a62e5f5b22ea8e1eaecd2e0bbd18e9a9754b585981f3ac4e40c2845535439d236a3f2a08326}
\pessHexLine{d728495ad4fbd4d72598ae8d8ba27445ad5f6ade420fd5b26ea534a4c2af0b1f27dc878ecaded0577e33afabb5a7193257e0843843561751c36dbb7eeb0c83c014ed7c73b1e76fadf4d8822072ce0e66c84f20352b1cdc4406c767037b4c58e57de256b5dca2dcce2dc9ca72ceb92240207a6c9b604e6607c393df7dfedd0fdf6c8a8479a399b921d419586acd5b8af6fe6215256caab15f9746cae10d4430a9}
\pessHexLine{b668c67083c90ff9c506d2f84645106f5c3d3926b96bf6c6bb45c1fdddffa1910587e8ef7486fe1647780f59dedb710c3d5e2b9e000b79970ae5166c5832d571b4e0ba9d9ab885a14e5d216d35c059ff49334db8b904e66c39034061168d4a9269871228c8810359437ed54aa22b880ff94b580bfd331279589dd1066e1e136af34a50e7f6b443ed17b76206fb9b2189886009cbc2af08f4dea772ecbc71ace9}
\pessHexLine{5d8678b3363ded3df338e847e5c121699d0f4bcccf745d9b329b65aeaae52072d50687a26cb0b74e5221d1268018073bbdd3e3607730610c2036f6feca88ff7fdcbdfbe1c8294500fa9b3d7c49ad58e36a0a902e34f850338d1e02e5fd2f3cf94df812d9326d1d75176165fc92388a9c2205df6d8077ed53328e099e63816f5c9b8296517f40e2837caf6bfa4f6f6ff48f9bfa51d7c4a74e426197b6e9aef52a}
\pessHexLine{378eaa99133ea920c567383f57b38c9dd7c93903db81fa3d21952d0249aea425b396c9dd0f604136d81e7afd023c30d7919de10f111a3f22d0485e0e14d5176236f27c84e8dcadcba5e7130ecddf6aee8dbbe0304a58ad97001cfab8fdd3ada8660e2b4f7369e7b2f698d204d936e23c67c1f448fc761a7cac5040386a1214fcc43b5930f773b380dfa54dde745872ede52923a58a1e068334857c9a6b6cda16}
\pessHexLine{da0dafc33b53043e43b091db5df7a6e785c4b612cc6ddf3b86089e37d078537e700380f434c40aee60d4a6b1d229a08507d1ed2e9b92d5e0b4d3027797def1875a6907a9497858eb9a775754ba48f3c419189b21afff396c2eb6e5c2b88f4adf50a2dfbdeda8681a9309cec6afabef4ee3f767c334f94b52187ca29a217afca24f39c4c78ef169771e5494a3276389c8373388864334f3411d32f17fe655bfcf}
\pessHexLine{c96bf0a61efa55790c3c54b784da2d61f2436d748ff0ef62b529f36010dd2be20d1ccd265dc6b0f9b4487a79bfd7c1bffec9f2dd7c30ed9e90e4796b3f7c6d3c7075e1695762384a303a1a023c7a126779cd46af983bd2aa7132c791070929a2ddedff4ce33f504b030414000000080000002100fe48c658730500000f0e000028000000486973746f726963616c2f496e746567657252756e5265736f757263}
\pessHexLine{6573547269616c2e6c65616ec557cd6edb4610beeb29a637d2a219586ddac0851a387284047613c30e904360102b72246d4cee32bb4b29729a5b10a4b7b640d1632e01da3e41efed9be8493abb4bd29222a3401db4b625eecfeccc3733dfccd2bc28a532f0806b23154f591e3f140627a84e2b718a5a562a457d2ce5455576b897ad051e20cb722eb0d3b9b5fb199ca0da9d3a250b90252a66b814c0d25456c2}
\pessHexLine{703181b15460a608190a8d60d82847c89dde08b848f32a23a98e95187133e7245332a53182913453908ab619e9368aa3062632a76cc6729e7953720c0a4da5046650307da163d8bdd511ac405db214e1e4fed9d936df3a8456c0099f497390d25c6ffa77a278612d0fa452985a5ba74c5cac4ceb6387dccd48f429a1adf50e6af7ef8b545a07db85433ee146b7d383cac88219f28380f1acc2212b78bef04a36}
\pessHexLine{00ddabb2091abfa5537a64708f4f1ebba04ba53b368852610199b591e4282666aa21986b901af6e198d204cb373f8710943475a3fd0ed00f45fed8494390797cfe4c19421f7a3b731d7b655dd98c60f9ee577774f340bddfdf7666bf0fa3059d4aa5d0465529a1a6d99f7f4025c632cf3c6eedd4aa393c6b6264c38e6a20b5891566558a59d2023e77d29a18ba225fa7382e959c2856dc23a5513d8e349f1053}
\pessHexLine{5c16a291a3961fdbe0c4052b13fa44c34ab89cc6a92cca24c3b137230b9c308fd85bf480a3c630193ac8326ef80c1ba48ddd735b2dbb94f6da73c7643d650a1d9f8d624273c7e7dc6689514031cfedd36dcf25e86a3ce62f7d01e9af3bc8d229119fbe89061912cb5041a5d11f60396d650b2a08838a53b15c92549a33ad6da98392735725e41914c8744568e1d5264f5e4330a0e90923fc487aea24137d2e69}
\pessHexLine{79109fa1b15eeb8645434ebc8f5356c2f2ed4ff58c6599a2223923006ef571e99cfc960af58471057ffd622d113348438ee6a1e5c8202e6456e5957e847019efaded60519ac5ea3a947683a6f44b5da15ed4064bedf8265f9eb9f1264f6bc1a115dad21de251c58991b534e9ef59ed0420a3cfdcd9eb918a712528238aca1218f4bf716170a0a4f67853e93b9821957a5114c09c0ce585d2378c2911fa190937}
\pessHexLine{f0cfefc29c9ba993f90e8414485a21b083e84e582f6be2a14d6163d09b9c72634ddabc3f2515b65c6af836db3d088604a6695d10041eb635babf7cf321dcb5520e4318faf0d5bac179d11cd4e0d1fa705c85e5895bf7b3a0dca93742b8b252ab0b0867bc1759b871af4b3eb55dab2162822f6ec045df9466b4d8d29184583b5f2124f1168296fe03b88419b030deeb53965d41f995b66dc99161a463f9fe37ff}
\pessHexLine{c7a3e7cbf7bf4717f64b8d737a6cc979a59edbc8cdd065de262ab996e3cdd63ac96d2b5cbefdc143a2e0d85ee4da8f14f9029e350e445e20fa9873092bcb7ce1bfa36bb91eb9c81d28c51631a5ec7e8ec5dd448e8762c31ef5378b82ae97b1011e737d6c225fd531f5d32cb1ecb4479c3947c784b25fd1eb82ed362f2a548b21b3ad9fa800120e41c193f636eac35e6f27e8edd0ad11766fef04eef9154d3fdf}
\pessHexLine{915d156bca5af749f7b0fbc5975b783397eae23f638e97fe983d3d587eff61cdcdf62684ab9b706e9951387fd68ae87fa6da365a7d723e455b18744598e0113336d4b49bd887e293a981c0f1c825388e43b813c6eec6a453d90a668d390580ae5ca457483c95f36618ade4e37c2dbcd351346dc2b9fedae479b47ab1d84274f2e79ecb8695e8daec0d6ece57479efbafaf63dfa85e39da7ea986feea5cbefb11}
\pessHexLine{78445d7d8390a4808744caee471b23bfb1d27fad3b37ada14fe18f3bd9c6b62e2c3a67ebeac836877f595c615b5d35d3c8b8a6bb89642dd9e801c1c4cad84b3d6961b697ec0d0c077abf5f5bab049f857037a9196c2fbb60b47095673b10174649e090d078caa89409cf7a835b49ec3fc98cbc8c7f6ded20bd715efbcfd0df504b03041400000008000000210088112fe2e50300001309000023000000486973}
\pessHexLine{746f726963616c2f496e74656765725363616c61725769647468732e6c65616e8d564b6ee34610ddf314951d49d9b2cd0966e1603676023880100ca401b2302ca2d55d1209f7876193969dc1ecb2c9017283dc21fb1c654e92aa262952fe20030820bb5f5575d5ab574d95a672750337a56f5c5d4aa1e73fdb067758ff588bfdb56b6d13956f992c5bbb44efda5aa25fc90255ab318ace4ebf838f4e3f59674a}
\pessHexLine{a1615336a0d1ee9ac2c3d6d5f050fa72a3113c051235887ad71ab48d87d6a382c6812c9cf3084d8191424b6f5e988a1c24277302a595ba55a5ddb10554359eaa92633a0b9622d5829204615580e904ca3392586af2182d29306567d9760ea7679115067d2524c2c79f56aba1be5548f1d75251ee91abd0c2c00de745d50feb1b148a0ec04f458dbe705a3d07ae5ab5c3065ee10dae9d953536186276a78cec45}
\pessHexLine{5155970fa20974b81a4da08d78fafc0812102ee1eb1f7f7d81b8a0b747f8fae7df20d36c8d092fe7befc1d694bce707601971f60f3140114e28182b98a2d08ccd631e1c90106a8f7705bb97d2e94bafb01f051c8068a79530beb21fe453473d3ea5c63ce8fbadc150de4ddbe6ef266ef72f6f5a8b7738d494211bb08c1821362577e720e491736c7dfe000937b447ddf926644e8f2e725a5fae9a9c2f40bdc5e}
\pessHexLine{3b635668ca9a91e51dc42d814b4e9f4ed2c4f09e2bb9383f3f4fe38bd9bb346e671749da263dba09e8acc7dfa7fb248d7b23b222a38cf6df650cefd759ba2138ebe1283a7420c8311fc516dbae0f09c47b4faf0b1a947e5d685aeffdbc1b00e2db88c70575d832a63accb76668d5885e865ec49c0f358254e517cefb31d4d411e29aa86afdb5a820de6827efc18e965459b61e57a1a2c3922b4b4290701e0409}
\pessHexLine{0dccc7877466593abc4fa4c48c1a5e1dc2f59b8a375fc9c90c7d58b0c1107110a5ba273e142510d098c693b5a271dbc07c9e0c0a0c42a2390e3a22991d61affb143a085154957eeae78796b2107687f09c6173c4ac22ee4cc79961ae28bb9c7c5bbbe5219ff87140a1656031870f5de77a25f1fd711c97b5d5ca7b6c989e23647216f72d5633d30fe7b3c1e409e84f9bf66cc14e59ba984ef450faf1f0f6d0bf}
\pessHexLine{ff80f274c383b36472dbc73939a47712d2bfebadfb56dd50a7ccd0a9421f83572f64dd99a983d94e3abbabc704c6f4b83e1d2e81fe6e89a97085b254987c5b0acee04e8cc3da0c37723eb9f27962cd30b3fda4d128978edb61a939d97a946c2704e6387eff3d778746205967f49b71ab78453d7a3616925753f37e1f83b479eb2c3bdd848fc25549dfbec310f045ce94f573d65d9bed8648990afd95197853e0}
\pessHexLine{71f74538aeaad7f1916465308931cd6663f513edb174a83127bd06c393f65e6ab10f3492f3bf5a0c13fb02ff0631749c712fa7a5854be9f82e80e8481e48ff0fdefcd2ff07504b03041400000008000000210062b32489240c00001d26000024000000486973746f726963616c2f496e7465676572536372617463684d656d6f72792e6c65616ec55adb6edcc619bedfa7985e85d4ae1969931a851315b0e518}
\pessHexLine{49e18320196851412166c9592d2d2e879a196ab54a03f42208dcbbb640d1cbdc0468fa1c7d133d49bf7f6678da93e5346992d84bcefcf39f4ff333d9bc94cab0cf336da4ca129e475f14465c08f54a651759c1f317622ed572906d833ba98a13a165a512a15f2b9e88eda02f04d79512e9339ea9dfc9ac3083c1870f7ec570aad099280ce3792e136e3259b0a9544cf064c64a95cdb95ab24bb164899c973cb1}
\pessHexLine{fbbc48196769a64462064af03cbb7507e594999960a928b460395fcacab0a99273402b42285236f77c30a33270c71e7c3828f85c68e016ecf8b3d3d39ae1e319d7c22b4096a2601b64aed73e173ccdb3423ca9d20b6156579f5a76fca27d018e1ece1af2d8cbbbb2fc7aa6849ec93c65475291d090f57102fa9a1d67d7d2b867875127f849d993ece25529148715f4400b13cbd26a68ce6f80559989e046b3df}
\pessHexLine{ecd33f648907acb639149de7a0012450bb1e9161982ef3cc7c3817ea42b042a602cba4680d5b032e87b5ad5132a30769055818523c982a21184c505626622fb8be64255fe692a730c69c6785665961d1d466ce8a54dc5893a462ca945c9c2690007e102c347bc49e1399bb6ffe11b2e0a67927bc217b7438602c87ea155fe085055e088683373a8c0efc76322f71982d71faee9befe91c9c25c95281d5bbbf7c}
\pessHexLine{bf0c3d9c178c309de2f1486a13d1daef3333a3178b08b41c663c44b9282ecc6c48402f494135c4d0a1aaf783aac8aeaa5a7338ee3706032842422f2476ac9ddcf14456d0ea9af4cab2bf510fe086753567e567108d7db417944a945c8913b9a075653533262127cb5f527d337e2d5845d04e39b153097e3ca21a06eba0dc53e861ab7b42d0a3e6f1d4c46a2cb445b016c43a33515a01ba04a180fcbf56c1f870}
\pessHexLine{5529e3e1bb841bf78ddf689ab15423513259e44b764654ce3f616ac1cebcfc0ba92ecf6b4e921947d4e9357ea0ef5d06651d0a2d18e8c8b9b8e0400ebc05a2f927f05deb5e31503ad4369b9c881c29c046b7b8114945ee5052ae423e16405224192591ac48f22acd8a0b985e57368d4dab1cb48b4be480c4671a69f15c0ba4088d5c0dd854a87c49c7b84272d776bfc9ec8bcc1440e472bb2ca87054864f722a}
\pessHexLine{0c53403fe5863fc6b9af0a17475fb3af40342715ca6ea47dcd8237a8545859e8e150ea43820aadfd82b409c194a231851fa65945d6f14ac1ce8c805228a7bb28c9b3a8ce1c2b29a7d1d3cc667364bf68c2735e24227d2db4f5b1f410cc0b4f0f32cd3c2b1e17f08ef726b6e03c41de65858714e42947105b09233ae8e7fc5278115306d6e465184d61a463508d5cbd5e92341c3028c1242a029c91a2dc6be3be}
\pessHexLine{ba9a8043bb44a1296e5096d9dd773f2cf448ea919ae623c7ed68968ee4e548dc7df7efc10643d4f62273b0a06814ba9aed4aae6985d402e31690c14b3af34c3f5aadad8d3804cce87c2b0961f772c889411522ce33cb246d789c75f0cd321ccca26b9e77cd6813db4b6ef01acb699c9b987c1770997e6ec2c8504fc382795620b1e0bfa9615114f69318a48c0c59c4220feb6c66dfba017c468af0bb311d1811}
\pessHexLine{5d422dae1cea59d6a40a3ddd8a79cd5b8808b6b0edf8752abdb75468166656acb0f18036b002cb343111f3124d491aa74a968e21321f2a18a22573d6c8f0da4f57767304e6cebda1712c4b5b68eb107880b8a2ad9bb53bc5e9fbfb137ce95e5ee4fd2e5f89433455cf61d582f04cdc9eaee691ce6e456fd755e7a0e6f43575a02d7636434a3d44a757e5a6bbcaeedefecb1e64aeb17deefadaa0173f5d2ca0d9}
\pessHexLine{017c06dba09f2ef6c65faed81f48e1fb3d6e62a81a193e8a461643ec7a68df87c40c92cf26369c7d83f65acc4bdd4da40b418eb19245294937f1e7003a2d9b0d2780448d4afdc6116d6ccb64ee80fd41460b7cfa4586a59514b42997da17d28aed2108a7a889b5814ecbb7e0ef283a15c6a0a8d80c2150deeab627b68c4490d52c5f0a76db6c94b4714b90e4da7593c4edb2ad7647789e75b93b8aa8c5b87bfb}
\pessHexLine{37968dba7d9a172798a38dd38f4dfd5e5a6c019118c3e5c3d6dd9d7da85934ff830dea76d1d991605cab88a7577ea1db1ebae4e978f34bb25992ba6bd0f732a62b4bff1723ce655ae595ee99f1fdecabdce2f8fd4c4e60d6b82ca09af20c85e728caf944e43616586df875a3fbc3461a571abcf3ac357fce77c84ba2715d115ce0e210e8e116486989b2377e58a01f1dfa55f475d7210a7ac132e8e2f0b71bee}
\pessHexLine{207d0a74e741bb7af7ed5f3d86799513d273c68da3d96930d7bdcb89d201f585117a715b0496363e429e7804eb0aab1001cd1fd8bfc75b1aeadec973bbed7969b1c7c3201ec643b712e229b6707573ec19fa801ab877f30184fd80f15594a7695328595327add07539b5d51cca03b4fb4145ff88057555261eba51df14b936f083d5b6954a1c5bb02bd65c13cf5e8a3f0a25613fe7fcd6c942a799b5bdb373da}
\pessHexLine{6381e1a5f08e1a7cbcbfbfbfb708d9ddb77fb70b659d3ac831ad7fadb6bfcdeeb3d6df6b34ebfe1e3491d3f658f0b9d07391f9c2bb9e3629653e2397f79eb5326c72f3984827bc20eb384dd5ca71027a0f6afd67b05baa9f54264276d2c6f44a481f78d97e9e70f6d8ef15ca96389883d02756d35bf42c4c5576b4dcd3703f467720e845ec49375a4fc24d61aa93b677bb0f433bf87fb79fdc4b0a87a673d7be}
\pessHexLine{7fe043c91e422714f876a6772cf36521e7d42d7a8aa746558901cd957b9576c34177ec2847d1a419ac6bd734cd3fab5ca427eb7d5bc0bd3f1736c65d1699954d42e6c3834fc75f16de7929db9cd6d85edb05ce66a5efe97c94d2cf1b94297f22636f4214fbb2a90761045d3d65fbfdc997cd6971cdeacfc0a1b5e1ba2a6897b9932e933420affabbb52354c59406b23db035b43eb856220babb816c17fd6a218}
\pessHexLine{3b5961908d333b4ff97167dfd8b309d7e0b622fdd4faa7c108a5b03f311a2c50622057b60b1a9e6a8b17169db3aef697d874939dcfec1ca619b64caae452980f342330a9ea693d8d847128511257928944ee532291389a112fc580bbf94142f7c3568b6c9aa1d1415707682dd4b59dea8f98b8863713f374ef51a2d276f243fe62673cb5ffe460d6a5bad67bae1affd9502667b4bbffe9151e89f0237605170a}
\pessHexLine{dcb0a7be38fbd2d3dcdabb7bf01472383b1cef5e090fe754199a579c68e73f2b331b8f5ecf69ca0e0296fefab9f0cbf1a7e35f3fc41daed80bfa17396cd1855ad889d4db3fdfdcbd7debb81cdd4032cfbdbca0d42d78fa1c4fa415ab8d6e153f41c3499329388b7a9229334bf9327a96296d9ed2503838250eeb908a8e6de55d9b7985fe9eeacb62ffcc62cb19f69f7fdac0bef2f9a3e668adf97e77c3e16f29}
\pessHexLine{7612bc4e3bedc0a0e5671b3b1f5b8dbffba14ecf85886f2dd064e947dd50f68a324a45d863fcebb82d15d2af32cb30f2a743ba323bdae33db6b98bb967efd0de04bb1d51936bc9d04da63da953aceb8e1eae7647ad004d7d89048d6836cc0ab6744917ae138ac1d91b9f9f1f7e6c75d86725a06ee496b20b4930f2b7a7b0198a396a746e1b8f5078cc0d2519531768842f852d85a60b411745140a174d9e4472}
\pessHexLine{74f534f6d3add5a2fbd013f713ae585cb5c519f5532634e58af4723e0fdbb4bf8d4b9adcffe2499fda34affdcd299f9d5d8cc4799bf8c9304d22d03eec06bd38d49d28dc1563ebf13dd81572f622b223e46c03b52be2f4ce78fbf9227d37dd4e8b084d8f5ed96faf140831e9bb7ea7e0b40baee3757577a38f8edb695fa72477db541f51e06b1c763d19c22854cbd0b580b6553a1279fee37a3f5515dac38e2d}
\pessHexLine{eca616ab5b711e17cb3a446ce1f1195efa4fcd8e13db5c59d43834dcd29a39dafbe1eefd837068c9fff854e7f444bdc9a9413773213abdb7d5d7d91fce9d107a757ff870cf364dbd9577f3d1f6bf56dd71424af1d7b4f73792d3febd0cb5c348164bc7597a26b2c564a386bc4ad91edb523f5cae4792a295da0b7a12f728d527a66d7519bbe2b2e1aad07183377508386d6cb96a5145715dae1b236642af20e9}
\pessHexLine{24fc8e32368a3ee8053de981a63f23fb00a2ee414ec10a057b91437085d4ece14925a329dbc79f83f35587001e74c35010e9f297f10887a334aa9e7a6cf30dfbc91070948beaef1fbb5c65580c0f7a13e6637adb75a2fb81beeb63d48bfb0f67de64edee27fd8101f8a3d6aa61d43a341aefe3a14d50f5459f0a71093f83febb099a0ed117b1e6cb195d71d722b7af958e37aef9a31b169ad82c644ce4b4c8a7}
\pessHexLine{c0edc0680160f4e30689ddea741976bebe5970d2b8ed0cf0ebc5ec14830602e8060351a4f467ebfff3f45f504b030414000000080000002100206abc0c670800009f15000022000000486973746f726963616c2f496e746567657253657475704d656d6f72792e6c65616ead58516fdbc8117ed7af98be9112c3c4725214be9381b353e30e482f819da20f8642acc895b809b9cbee2e2da9ed0145511469df5a}
\pessHexLine{a0b8f7a2ffa4ffc4bfa433bb4b8a9265e3029c1f2c6a7676667676be6f861275a3b4856f85b14a8b9c55e977d2f215d76f752124d3dbb7775c979c1523f198e60d8a7fc36ba5b7a3d1f367bf80cb8a19430a2064d3dae7b99256ab0a16ed72c9b501260b58285b42aeeaa6e296c382554ce6bc7866b9b160b5e006941c7196a3526b412d8163185be01b560bc90b68345f8a4d0a17cc70a899f9846635070a0d}
\pessHexLine{57151a4be1d9f3916435370dcb39bcfbf5cd4d17f0bb1277858855c32504f9752bafb951adced17f907d8b47afd0e5455bacb83d94be2f3537a5aa8a6ee14a4861f9ef94feb467f9a6c41c91d4c5f14e2bb54c5f8bdc0a4529eeb5ac6e73dbe23982e03bca9fdb160497983b51b0231eba881ed8e8162e313340ffae3085d5f6b7522c95aebd0d93e347011762f5b6e19a6112cdc8709ba98622c4fc6ed08ab6}
\pessHexLine{0bceac815fbda0bfd1a8e04bba86462b4c97117275c9abcac01fafe10cde6f1b3efe016e2f555ddff05a685c86eb39441217af63389b8d005e8d23393989c772f2722c6102fe5b347de1e51fa693d317f164fae1e5abd1c8961c43af9d43bce8cc603e7991e5de2559bdffebbf7f8088e113de0148b8ffdbbf4886bed015c0e9383a4c6a1a8c018b532e5dd5a546fc814fdc0600f2f1bd2ab016a2652b21dac0}
\pessHexLine{d6fb81fffd78ff971fbd9f1866e750f05c141c35eefffedf6d1c43f4064192aae595f45b0529616c2211711c07f3a87b2c7f7896192cb6a884d080bc6e1e758c7afb8ec31ea635aa5308101ddbf4547068a2647708a49c34234a4126290759c55d30683c4ead6612b342c0bf5468cca9ad31a5d942b588ee4eb1b35671ba2194a4f8b4b2e54cf671784146e1a0b65ec32d4ae6c02c8610048fdd5b162e2df946}
\pessHexLine{6bb67557e7eccc7bb7e4e57b864ed46a8a07c80caf9620bbe5baed15f091d6e9438b5569f116a20379c597165e79312b0a12d38757afe0c4e52e2f995c712c3639d9554fc886bbf00c950a83540ab70fef9e029715b1ae407654b2dac2adc913f43edf2120ef2820ebf87450fe8b87e51f35287b87fc0a915d2b2c01145982285b41d3a183cac625e318cff438594003b6d7af5d85e001732d1aa40cbf1ca785}
\pessHexLine{a8b934c81b5e33adc41df7b8aa52c9909ab073f85b9ffc725c4fa6847f979b3de0f728f0d9a26474f756d25adf645e8700d0e17b2a4b6a52e9d2715cd687d29d1d6374359fcdce5d5d6049b4798e97174ee6ec8b62b3e78148f335b32c5d0a5e1526bb6355cbbfc8a27c50ef4b5159ae09543b0c76603e9253cd0ab101319b06f6f004b314f2dad5db53b7401bfa14c2ed7e107ebf839b94fb8a4f5542f2746e}
\pessHexLine{12e7c4e1d12a07ce64e8b6664d22d02a96fe7cef82e176778e1013dcffe33f4354ec70b0c01e9e51e70f4d200a28c0f22ee9517e7d3aedca1b53aa6ae608303d49d13f50d237b3f34d5789d338356d8d8da8abc0e907e98b12db4f5f8bc446de923fe83c30ee8a34769d3da42ef57349cf37acaa90a94dcfcdeeff8552154172a5544107f8fc67d8dc7ffebc31097dacba1300ed7c22f219c63d8dc7a8e3c57d}
\pessHexLine{c8804358d1ba4903d0f79a7248d23f811415551d653f48705033b0213551e25270bcc35c74e488bc76976032b1446a854d9c52c772a7d9201f6d9dfdbee7f9de42b6d083abfc2d94dbd9b9d3dff6fa705b6ee7fda6c3eac52c64146a28b3b61e7c0b25e6041d8113205d398d834155f3150bd74997b20a108672765ec6c923179979db7d77298958b14cb04aa61f4e4fba56d2a835f506faf0bd810ee5a11dbb}
\pessHexLine{67e7bd6f8dcdc316846db7546bc00b45d3a7a7d0ef4197ddb6f6883bd7a1babd27b4773ad83b1d75071f355adc21a2a18392692a61314d7528c068dd17a907940dd04a3c9a6824b7b0360426da35198aa64e34c3677a18515dddce134c2ed69a5e565e907592fec2d1c0dcadb1b3b3c5d9d9da2468cf298cfac211ae0a77d16298917d76e2eb64b1cd72a4040325456b672fe0ebafce87b5831e92d226389e67}
\pessHexLine{382373f7b06495e1fb75e42bc56d0ee9a241d7d0007f79483407797253edfde77f229dfb361c2d2a957f4258ac3b5c22b9244ee563a72252a41212bb53e46ec4290cd94e2dfb8487a675f4452da035ddd78ff43108ed8ae544fe4f0fdf6fbae11b1fdda8edffe3073e4c5ec5e397f18e5f9d59cfad61aa7bfce0ceb27ff2a35e7f5eacc23754f6c21a2fc634bbcee0173cb90d924ba972bc3b3cd51bbc8fe987}
\pessHexLine{857b03bb204bfb33b227bbc34c87c51b5adcdf1c56ae4222bab3f7b8467b4081af87648aaf9d843387b134855e791d94a7e3c3f8c20e4f0269daed5012fb755f205410989f07d5b0e3fd2faa0897baabf1cd80fe3d7270b83b34d0cde2ee9bdf10b0386452da90d051f8ef03c174948216ddd661a6e2f9cee7c2f13c426aa5bfd12be840166617b29bb106df3e8bacd0aaf1b688419c05a2e61e965ecd017361}
\pessHexLine{760efc3bca8e0e0e13e431d2abe3b44eef45d174ecd8cae7eb604f60b4d895a84b2656c7209900180b920931af9b6f2a8efd4e87350a9a88d8359c61c7ab44ddbf8a60acb4d1bd8af41cd96be2f6c71b893cc30170af9f10ae0e9a5a3074e172e331dc061cd35bcdb11c399314bca8e65fedfa1374324afcc56877fa0bff02e809cbbff184c2cd1c92b0fe2875036c8d6f9c32df20a08fbf70650f5eb87a79df}
\pessHexLine{c3faa6e97e183a04115eed7162fd3208c55dec448d08a5f8104b8c04e8c1705f9d6ee4c7ea3367b3206da5b88bdda0f6d17739c2bc808fa383696660843a8f4d822067bac8c808092cb2b997e0b89e4843a9412cd24b21dd0bdbbb859f3101ddee9084de95bf43d6fd06f0d32f8d26ad9f9e39e133e76e5a8c7efeb455c40ce12c55d59de6f871a24135c47b0458ba398b56c38f22e8c3cf4804d261ccc94d32}
\pessHexLine{686908339667380e617a46c86d8ffe3cf97f504b03041400000008000000210061c553be7f040000650a000025000000486973746f726963616c2f496e746567657253686f7274457865637574696f6e2e6c65616e9556516fe434107ecfaf18de926e9aa32784e08e9ed47245453a1dd5b62b1eaa65e526cec6d46b47b6d3cd2e20f18050e11109f18ef827fc93fe1266ec649b6eb705a4561bdb33e36fbef9}
\pessHexLine{6612b1a8b571702aacd346e44c665f2ac7e7dc9c57b87f9e57bc68248fc453666fb9b27cdca8dee24831b9b2c2f6e7635688c67eadcd7514bdd8ff003ed72a37dc717062c10ba80d97622114332bb03953a04b60505050b8e6ab1484ca6553083507e12c94c25817dd70234a81de08658ebe723fd7daa011c3b84be114b7368313965714bf142dcc393a53805c3788ab802ba1f4423019198f2f45c346e1be15}
\pessHexLine{73055c350b6e98135a0153744d11103a23387cab85c2f0fb2f22c516dcd62ce77076727efe80b89396e70d058874cd150c8f880bd862af5f9f725648a1f8715320e4eddd8bca705b695984a074e999d1baccde8a9cee42885154f012ace335c40a5ec1dd4fbf27102f2d3ebec3da756b81cb2f8482f84aeafc1a142c6d26b99abb6a74902478f855ed938fb76066674c987be304fefe8322c2abc3084022e031}
\pessHexLine{3ec2a3ca67c82d88ec06e90e666b32731cf120b4ccb16b1e8e131867079d4d4d57a1d93a3bc8b05a05941804d502876fd022d8382624d9506a99e1b54465a20428686174dd05edd042c9a4e5de773b2d5439d2802cc5b5b6fe92d1c8074f159f0fd709bac7842c5d672f4763fcff782f1e92f70dee24a10894f4d335d850d6da4d06a55063a6e67c775d86dcf93e80d8d799ac120c43d0902c8fac1dfa45aee2}
\pessHexLine{daf005e8c6d58d7b0e94672726e43e6a7600878fc8e2ccc8953f2724572bf4b1d8fca0156e5fa26fead1cd90fa86a70431dda988ce8064101ea718c994328a6a236ea88e3d6edb2c68567c7704c708f76255f31f2066b9c3c5d1ddcfbf75623deed4886995dd4958b59b248f7035e9920fa956b4bafdb1bdbbbd6d6dea83b649f612ee7ef90b4a686104930d2d81746f627b1b0c9e2d580d6592214a348f2748}
\pessHexLine{f9de80ff0d49a8e1c6b729951ca754857bdf8312a4e8c0e0a5bf61eaf773ad2cde8fa6a2ea255fb11b0e554b112b3c8baf56de2f191c3a3a448f98ba650dd59a8257f8d41bc365b59e26c16550367f73ea5588e9cce8f6b0c2ac06ab9054d878cfd0b69133dbe4f934c4c30674f0d9eb37a0177cceee85b7a491f73f6417b8a5f7c105aac306b18dbc15c0837edb8b0f3edcbbdff874f4c9a37e3c78996c6a40}
\pessHexLine{0d54f9d576833dd78d83ee2b07c3b31b968710ef1c657178b5744b4caa0b3121972dd43ba648d49794245a7942362614015f9a33c9f1af749065bd758e5a7c8470302840dcab5b90ba37d4f4d791b387fcf84abcce1986ba8ca9f6b8d2e54c3a2f007411f69d4b10eeb6b4fe7502ec3ecb350ab24c27415a41501dc65302d30d85e10c2ca97c93a0fd1666247de2a34d7a477c59c0a6350fbbe61c0abbaf79ef}
\pessHexLine{501b5d904daf75cc39fc20e9bed30315ac28e8887ef08b049b108be62593574141bbe675f2704eef1827a3194dc4255cca2930fcf882bb5fffec91d9f593b8864ac23b2bbd84c9e8230cff1f5a05b50045981393e9eb403b25a2247d01e1d0ea8a7a9a1235a95da755358d228eefe767be81fe01504b030414000000080000002100b07eb69d67090000c219000020000000486973746f726963616c2f496e74}
\pessHexLine{6567657253686f72744a6f696e2e6c65616ead595b8fdc48157eef5f7178b3331eef4cb302d193d928112b6d08b02bcd4a3c8c1acb6d57b78b71db9d2abb2f012408110aaf4888c7dd8795805fb0efcb3f995fc2b994edeacbe422912819bbaee77ce77c5f9df2e8e5aa360d7ca16d531b9da565fcbc6ad442992f549a97ba52cfdaec4e3576a465e0d32a2d7756dbe361f94235a3d127e73f822f2b05b5c975}
\pessHexLine{959a1d9834d7dbf3c66805655ddfb52b582903595ae53a4f1b1541da40532898e906363a6f0aa8e7d06c74a646d46cdb2537e063a9e63844e945d1d8189e57569946d715ac4c9d296b951d4695e80ecc4dbd0443c3a1a947d41ee15885d3d6ba5a80daa65953ee789251dc513569a3d70ab2a2c6179849e72c2dd32a53393446a918ce3f1955e952d9559a29f8eaf39b9b0e8a9b0201fa4d6dee46f50a6753d7}
\pessHexLine{57a6aee7f1cf754686121a0f803b4a6733a3d680b373985cc32fc9fe1bbda808d07378a1d48a4d69d81ba3b2d6188536c1bc3660711c5a8748d9084d4fcd82dd5b2bdc6f956a43f865aa2c2ddb9eab79376322fbdcbff907dcfff5efb2393ddcbff90efefb4f6a1f01fc013693c90657b69389b570fd19b601a24c66e06434d6adb6b1602d77068d324bd88085331e145f46fc637c7619f28a490409ae04c145}
\pessHexLine{842d14e7daa8a55b28b12b954180cb0df685106cf1952c0c61229b0cdb6ec3f812ae619d96ade277b87ffbaf830163b8ffdb77f81c97aa5a34c5d925593edbe152baca5b8e0f8d5ca84a99b4d4af08c22d266453b0c5952ec960ce19b8ffe6df665e46a54af0c7fd37ffe111595d59f419d7d0050dcd52cac87e096f118b54825bb12e62a3a76e00af41931cca00f5ac4975453ba6d10cb722ab71fdadebeeed}
\pessHexLine{c1990bf3d42cf6b0ffe1fb10d288d298b64ca1ae30ddbb8d095a074642fb4ea1b5e4f4afd3264ef33c41efe887f0670697e4e76865f41a490b5dc4d8fac4a4d542bd3f62e73822c62c9d607e851c8e8388f9afd8bb37bc8b96d9c0adec9ada24d7f3b962221082458ad42d69e4403dc7b7d8aa52658dca6fda257a467b04ab9a12a39b673e785ea51632af5eaa452a04bd915463c330012ab83db711429a1a54}
\pessHexLine{301456ec4399abd2a6c5e402c4d588605d2092a66e17058c0776dea91d262f822730aef9492008d667816540c2b8a93154239e61504efc29484bf81a15171f5163537c7b6a4cba73d1f056842f579cf94c7da13c6e43a49863b8ac17290990c4c5b5631254bd185475aec8c2795d96f50682f1231bc656bfc2bc207f2cac7182109786c697f1382ed0ec27f10c0908c1bcad40133bc8e05b2dde4d9f84118f1e}
\pessHexLine{9ffd841057a55534bf52d1383cce468221d17c2ef868b49dbb8124ea64dfb5965d6b7dd74231b49ecf3f1e5299ca11c164e9ac3982a30d797d872409182fbb662973ecc620b4d76bc65960c109d3270e05b743e3cdeb38d25618859ce1c0b7d92e112d2ad687ae9f882a4ef8e17b66996e54a25e267c9e16eb68ff55148b9933ab5b0ae0a647b938dc66c3db6cf610c63102c4061ec3f8b71e4093cefdb249ea}
\pessHexLine{39e910fd8f18a28e39cf70e695d00fb723c1c2a1343741bace056c0961ce5a4bbac7afe4962468972609ff0dc487043841c2e1bd5887e2690fa27a89966354b815911231572f2324f5b46b645c2a1eeaa28dbe7feb9ed712a7635f9cdbfd8ab8c074e46d8241b00572abc5b5d6b482d155636ac043e8ca9d04186276612aba306b75991f0b734f8d497ff6736f5f0050a2fb15009ed7b7533eb063b55c35bbe8}
\pessHexLine{42ce71ccc708b693c976af2eb0ed8c5de4cda92ae04cc7b31fb6b61f74b75f396cfb8ebae5a2e241e2dcc5973e7570b3f8d2d1b5a54a831ac66777f88fdec7679f7a05060bc403a06cfb7747699ffdc794972dcb3aa3316fff04faf1b6ab2da29eac671ae97a8d6edfe2c3432a21a71ce65c87976ba0fdb7f640193078edf27995ab2daee68e4bc235bc5de356c725cdf6a0a4a1450f8b9a9e2370cb36446456}
\pessHexLine{e47822f1ee369d5e815d9558a93fbefa8cf26ea87cb6b415573e83321454627ac28501c744c7a14200294aa4ea20202f98e2d41a0e6b546adb7410a3529c02f9720fe61e045650268886427be44ab106221eb9b938939e024d198a063017a79e5dd2d3d9863cd45331f008b8c0af60515842ce47812eba69f2f86bbc41fc2a5dc57855fabc54cb274e86a6bd3af947182b935f61d18a11629c302aa78469a8a0}
\pessHexLine{4e28547124503823ab1110ac5282616ac827c2b710d3924791522f8f75cac9cd5c1ba4cfef9fc2333a2c772bf54708489590382c2baed878e6a425ec0877b29753cba90e9ff8eeee7024375cb9d136a221cbb4c90a304816aff2e6bcdbf15af21899ee36c244c0f5a9d3532ff18597b557c4ba59af2d6e6aaf2a3c3411fc3ec2f9a0ec15e769af08c3b6a515c2e3b56d8e7cbe41b39f4899b4653fd8b490c4f0}
\pessHexLine{98f5b8f221c9df4556571ea035fdaa4c7089309b14157261e84dc13c9c1e4290d51f17fe7d0482174e6e0509398285f9dbfbb76f4bbc8276e6c965ee0525d00162d213bcc0003d2adf79d93b8191e7eff43dca261ac6266e4fc956d1b89b1a476c0705279f4cd8f95ab29b86476222881f5ed0222a74966d99d836cb84c98316bbbb08b1903eb5fca2c63b48506e4853f64e39f4da1c1c74fd2520e86e01d2ee}
\pessHexLine{5f079818e451b9a1b3c9b534c3315fd28df30241755d726072f636351f9ba3bde35da2c6e0189fcc7e5980b69bbe63471d5dcddb9d89c1395503922f3bbc522cd395acc9e10ccac8846104540bec98b3213a3fea2b05a90fe8df9029e89f7bfab1c7f00e5247f20f05d67d0ce9e221b378a050fb7707ad7d967ab9d0cd8e3c958968e2a9c386b2225dad70def03d80e098b302f8423227d4b08b4e5733f2ce9e}
\pessHexLine{3e9ca5c4b30bdf90e4d313b86c6a73f77f81c5f1770883e99fb01494ec937af0ec721c3e724711edd34fe89e422f989ff6d01e67b2f075b657f04dba728cf39a3aca53c60dd529de4f07bdf14a903dbd79a8123b9220de7befa3d0810839abdd5945322315f65e2773692f4bd01b524fff00f7cb17a93b38981fa23ed05f5b0442f3311f1e8eefaf0edd01d29f7a387ab6d2c443f973ca2d252bd93f75a1a673}
\pessHexLine{2130c387a8eb8755e6d49f43e5090ed48e78ec7364d0a3537f1ed6a841a27a34d33dbbe5e8331d4ae6540afeccc34bd6b87ffde7a31c207fbb1ce846bda65114bff7b91778a0859dabb9171cb45262b39f1af7afffd2abbe9409ec8ea50a57ce00fe1e8c4e9bd09bf486ed9ac105b665857c651cce7bd68bb3639b1fd073062e19564ade2935d65399f7aa0b2e5a95f4eb0e4dbfbe6020c8e5885c60e2bc52a6}
\pessHexLine{a6ef87c36e8f8695f647f4560c7a4292abb07038fdcb86ff01504b030414000000080000002100ce11a6c6fe040000880c000024000000486973746f726963616c2f496e746567657253686f72745363686564756c652e6c65616e9556dd6edb3614bed7539cdd4976aa22d980166d5d200d1674f0300c4bb05e14ae404bb44844a234928eed7503b66018b2db017b833d599e64e790942cff34dbe00b8b87e7}
\pessHexLine{f73b7f9475db680b6fa5b18d9639abd2af94e525d75702e9ef1a7d1349cf72ae58b531d2740cdf4b23e7157f270b2b4c143d7df2199c97a5e625b31cace05070cb752d15aa9639b49a57124f4c6fc0906eb0dc5803cc02bfe54864d6f2bab5bc88907521d75071555a014c1581a3e48a6bd45e80f42ec00ddf9c00abaa66255519b8482dd806f452a5f0e469a458cd4dcb720edf7e797575185ed3720581fa96}
\pessHexLine{b3a2928abf591625b7fbd46ba139ba5e15b00bc125ab65b58163b874c42bab97b95d6a1e45055f80c999ba76e1c70a5ec0c36f7f2510af0c7e7e8d68f9f38b490410c7444817527dc754c9219e574d7e030a5626f5f88c4f9324ad590b8ba5020993d72885720e0554995a76c341a6b7ac42139a157269c23149cf92d42c6bef12a2e83dfa183cfa1962865f9752a1b987dfffdcf16ae143665bd3399a1ec4a5}
\pessHexLine{c07bde2c2ef12e5d71590a9b047bad96b7a14a1acd6ba890339b374bccf4c773b479bd69399aaf7a40ced1f7051eceb78ec41701381faf9746cafd2fb07eb8bfafcc092cf0eb8fbf2fd069d2e53d751e0092a1ea101ca1a609cc37a848aa02d3241b85b7b0925620ed2750b272c16123b873de28036b582390a2035cb05b0e62ed343957d6e8d3c6c92403064b0c281513641b101b52ec0536bd00bc179b59e2}
\pessHexLine{c5e8cca05108f67b07284691910327ee84c10c4e3e1e4ff886d16d9e67f5b2720756147853d7703183a5a17ee9a815cff08fbc17d61783efc04b96e35080b886b9b4a6ab535f0135d6dd28fe62143f1bd563ba1e9f3e4fc6cff170fa2c19d7e3cf0fb3ec956675a31a2aad39964cd117bf78b8fb150f0c3333f7c73b3ce6782cd0a48362c72986d294c51de29c14522aa170387ad8862cb39750223ca58ea2ce}
\pessHexLine{2daad96c8593e0b15ef4b91854373290f978d887a31d67fa1bfac23ca546fec847671fe66eb6bc914e4d5778154e1be14efbfd1d75a5e30112ceec56378ae050a514567c61214d07fc773dffd968df6a10d2d49603291a1ba1136319ba3f76332660f09f47cb6176fe17205d14e484d3e9f48990dea6c635b3e542b5d4e3bb2e0563132fede57c770d7b85044e080cfe8347301632b59a618713e2c96ce00b4d}
\pessHexLine{8e4333dd3cf1410d02e8c4c481108cc7c45ee8a61d6a991cd33d8e8f70a291befd598b0bac0816f52a84475ac25546d2335ab44204b63dfc44e8ef23e65d9206f1f933da77f305bfa98a1c8de0d9aa9c128fab26d75aeab060301de42de6019b92afb1466008fd9d9f7f1d0bb93f75140c0abb7aea391de593cdee6e7dbfc3ab97affbb0bd8a78b07632f7f32b34a3993c680499f4b606868645d4ad6732980b}
\pessHexLine{bfa8dd40c81c7259e4e320c8701a67cc9826275e1f75474620e9cfb764e600720e27db59854b3a73cf268feae3ab3a6e75534b83d9c2e790c5aa63e3d357671f54d7cafdc6677e942937d2f1ef6c6f92b91b88cf462a491e1b602ee78fcbef897763a7c5b75c9ca3a317f8da93056d0d455b20773be0febe7f6ee0f9dfde182e98e9a00f43b6b7733e4d9341f538075c4b85574d665a9ebb0523f2243ddd32f9}
\pessHexLine{2e9940cf860a1d8d410735c91cd4e474d6aff223c543de7b86c7cb61973e280f4af476b366e1e797b67b451c2ff729a1be0522301db53eeda1e9dee4c956d07b8dfccd0287a8f36b37f897c0f24c2f2aac639c469f7885ff03504b030414000000080000002100cdb74e35720800009e19000020000000486973746f726963616c2f496e746567657253686f7274576f726b2e6c65616eb559cd8ee3c611beeb}
\pessHexLine{292a3752e2d02379601bb2678178e3851304899119c087812250624ba4a7d5149aad9134f021118260730d10e405f20eb9276f324f92aaea6eb2a99ff1c68977b112d55d5dbf5ffd34b75cad2b6de0ebb236952ee7994c7fa98c580a7d57e0faafaa52f54a4bf27395c97d5dd69ee06b91e5b254e2bed0a22e2a99f77a1f5dfd0cde16995e8a1cb458e0e64a2803d5024c216096c94ccd71ab26d6575ac8cc94}
\pessHexLine{9502236a93c23d52986d05469702be43b9754f0bb3d18acfd6d94ac0a2d4b5816d6994a86b514356f39ed1425cadb2b53d95c2db4ce5659e19014ba1846621bd4cd615cc59b71a4a53a37ef38daecb270168b4ac1390e8024036c857e530afd41c59283e8d4caf3eea29d4a15e677301df7c7577d7f1d3b7957eec556ba178eb1b5d558bf417e59cce667a0f471efb72932f8581d7fc78e5fc088b6aa3612ea4}
\pessHexLine{04646f6da9019fa0da98f506bd51e91c3203229b17de26f4a9144f42e261dd63ef954b4516a1956860d2358ecd95422d4d81aecc9e84ae110564702e16e44218c3cb9ffe062f7ffe6bf3fd6bf2d5b724fadf7fa7c51ec0f7709dc0146edf40f4f0309924c39817d56098c0352ee32f4031063218df325b05d7cd225a43cb593a4c2992d11d6a9c3e0b5dc1780cfffa67cc84115225593a1adcf4f129b53a0762}
\pessHexLine{f2c1f082a008b7e26663d66ee41fac010c0630eb6cae4ab5a92feeae65b3d9557ed49f9d984051aab4589156d3a74c6e0444a89cf57c8c5f9153374ed14498551b958b9ce4d4c074b8b64731a5ca378c3a5cb5e097e573a99648826953b0abd8260c935e48fe5d6fe673242f0b5a9c679458397cf1f91b44cd6a0d0fc82609e5256531e9ea3baf100c97d41dc1cb5ffe01d14d1f2314f7a363cd63e7821f65c1}
\pessHexLine{7905272756b1ffbd658e4bc0877f0114087dfc204df0d4b55b65199592fb339e688295503e384ba60881893bac30af338d021d87229b38d1ac5e7e49780b57bf33733bf9ffa256e777b6c672955fd634296618672a01aa52360f82b4bf58041e26b604340560371eefea302deb0d1be3b9ee6a9b1ee502aebfa8376bee353b2aec8ace2235425ec85a003f26f4391aec9c19838f83e4712c7d02c93a549961e9}
\pessHexLine{85ca1a13e9563d03d19c200f171baca95286c9424514b5438b5a64cdf6530b2e4471c78636899cdc443d27453781bcce36898e558e0a9f53d1b2aa38c1deff01762fefdf63c7f23ec0042bd03aebc6d042977be4a4beacbdc7861f667147f1c945e32d3c775c5149c31d44b33d1f8e837de381bdd828d843b127094cbf6fe81174fb496c4f05f0f6ae0bb1cbadec379949571b39a554b230ae56629959ccce37}
\pessHexLine{e677282ada360eb55eccc1b455eab76b363ef218b63eb76046857b0eaf6249da23473cbbadddaaf43d04b7b1eebb2a96bb5d1dee8e8e77a50a1340a6437faab3ae9bf57556334c6934a289cccab4bc91193eb6b44aeccc655a22554c1b115354bcd25f516e7160b87b1383741827365f31d534fe4321f8401f7c6c34602aea62db06573741265af7fb447c3508910bd5968ab3a1b45c65665ebca5d986971ab8}
\pessHexLine{06a0b067124f99786b5dddeb1482b61e62daad75f9449361a0280268e512eb4453afa7f546e431805aa6746a102e8d78e9169fe9c115433712f9f2f130f52b0de89181cdae6c3c9e8dc75b9cd18c2568f3a72c1c02595754323257ae41b4c5877435b7d76dd5695c951426298d981a8ddea087054ec3ae3b20434ea7090d917d3eecd22874114e998fff651cb9f858b77d1aa0c47a27adcb6731187e16f7f1d4}
\pessHexLine{3dceef6e24b687079f040786370d009abc0b0311665c180d4f6f0b7c3876c8936c3da5d1210dc760dbc4605be6a6a84957e337f39220e4190ffce9dbc60c6b03e4416064a2279f3b67376d9e6e26e8cb515f929b62f61357f18edf1a8f00601b4766540b696b2a45ba5a6bded15b785857dba03e5a192f873f1ea1c974760fb44b0c251210cf5ac8458b6ae81a716cc292d9db01b07574300706910dba922db7}
\pessHexLine{c0e76c2f4cd338c5eb08c622f2955e8a297de97289609f72e360d9dc34bcf48397ae7f50bafe3f4b5f38d7767a3ab5d6460e97d91df54b1a92566235eda06e4a7f638c20517cff86fb8a57e3acb8c38938fd9389bb3f87f04117aa83e1c8a3f55cbe7fecd2a08398ef9cd7a2a68873b59198d2114f68311ae5a261a34411c9f29c22425f3622afac9e89de7d8c96c34d1c2871b8a0040690f4401d7e4225f2d3}
\pessHexLine{e6d6a98c93def1cc7faed511d5bcc8d4529c49c0c169560cbae362fb53f34f6b6833491c4704e93b7ba1a38e46830feb0591e3de80aca16ca75727c1df9c8f5a45eff426430529a1ba90507ad2c72121c8d1c721c1c26d7b3b85881d297960712cfb5d8de2e415b2402b7771a2175be7bae6f1001adca1dab1f399e068df78711a9bf00ef5e82a78db70ad771ffd2b083a2135a5fd46d9a6287146a48f519cc0}
\pessHexLine{23bf86681d378a512f1e07b4054f5826099ed133debc9ef15478a61d11c8d0cbc35e3b22b043485f1af3fcebc07bbf786ed0a313097bc1e13d9c2c9390c5e4481d3bb2a8e6fe74ac17dd774ada6ecb2555ae517fc609f7257562d55cabbce691cef27213d4d8389c7490b0e3ba3e769cd7103ff82c44efa771e05ebcb28d7e1faad29982eee85777dfedbca39dcb229b490339c010f5bef3ddbe52343d4c7162}
\pessHexLine{e0be400d2017f33217b1e39cd9ab62d4ce7cb7e7b078ea2107ce737f7e3c601b4388380ae750a7a71f41e1a6ffae7fd7f5f427c100c55ce6889b66bc23e0bc66089fb0aee79651daf7b8d3c2bdc89dae339dad84119ac246f31558b0d11d81fe0e5b36ab99f77fd01fa4585020ad889391cbda97bc4beeecccde3bf7fe860c4a56b349e3265b497c49b1b3828fe8c5cc271cd8dac37716f6b521d7d36c195ec8}
\pessHexLine{f930ab6305057dc80afe415171b7b870e4a62d9ba91de04eb2ebddeb2974d7d85fbb29e39cab8fd91eb18c315b423e878b7c42d9f6d0c97b357647c2eaf0e701eb9650f985ff52f80f504b030414000000080000002100b91ef4f7830300003107000022000000486973746f726963616c2f496e7465676572536d616c6c5061646465642e6c65616e8555cb6edb4614ddf32b6e7764c0d08d8a7661c4016c34}
\pessHexLine{450ac4ad50150890202646e4889c9a9a21e7615959759185fb014557453659b440f7dd277fa22fe99919cab254a795206938f775ee99734762d92b6de99930566951b1aef8565ade70fd359786ffe064223ee5f18cb3ba13924f595d0bd9dce378ae6ad7317da699acdae76c9524470f3fa31f5b4e3d62784d0bd67573565d9233dc9085c1b025be90075611ebd05c68dbd66c4d5a398b82c44ce27d6b0f71e7}
\pessHexLine{15aa14744a9a5ba72512f44c6812068e95f2e5ac22206b84641d2d99b934053d3c4a244a9a9e559ca64f67b36d77b325b04d03cc44f55cd276df6a57213fa7031ace5cdd707bb81b688c09c2f24c8c8bd3ae0116db2ec10b1d1245b17070a4a9b852f6b4aab831d8ef01014c777cc6fcb74e925e8b2b663d1d0b72b2f774a62b43c7f41c27419bb7bf66940e788c2b87d5c1111753cf533a9e094287ace8b86c}
\pessHexLine{6c9bd17142787ddf5ba124a5e7208d3efe46fe17b613188dc281a55b5a43a69519c329f5100ab5f806b10b2749d0c9137f1aa2468cd8dcdcb8e25196e5ffef35c9f04a12a964a596bdb36cdec58635fc5349bbfe0e3ac71a74a6db065e082b3d8f2b938df87b67dad033a587b4f8dc729f972c22541ea12ae642d66034721eed8957a6d27c4995d29a57760fddabeff84bae150dafff7d44a00c1b3bee36bfbc}
\pessHexLine{279905fa53e3c5086b3ab9b875c82e26f498265f7ef56072211fc0320f023c13d620ee6232866a5ebb0af081e0e6676260736572f67818cd505dc363e683f800001d32bd7e7a1dc4875c46d48ebfe0a269e1950ec72743367219d34d8e376f7fcf8ebe08c1c655635c2072f09e209de66b3877989537fee90ebdd86ed915a7f6da1b02b4c2622690621927a4e4014a89d30f673676e79b5173cb305c9b777f2c}
\pessHexLine{f266f3ee4f9fe2fe9baa88254bcd200a332223cf7fe4b904805b28e64e9ebbca28b7dd49b4b1a006014e2e54577b49e241afe895d756a982f4b6eeaf61faf037f16b0669b4263ee10a83281cc93781c55d2792e77cd8ef651f837250a047704f707b9db7eb5cf221bfe4ebfb09390f972097fe7a2c2bd575c2f83141bae2113e13c265cb8790372246da32d78b2eefb5fac9ab3b4e4e9475d12b3f03e0cf3348}
\pessHexLine{ed1ae103c5e2bbb910f28a75a2fecfa90db7d49d598de29a332fe30f7f6d2f9b99ea5c18eb084263d09d97e29ee08a55502b66c85f542e3bf97c37f7e5164b79fb468d24e120f553ff05ff00504b03041400000008000000210063ba24654b060000fe0f000022000000486973746f726963616c2f496e7465676572536d616c6c5072656669782e6c65616ea5574d6f1c4510bdcfaf280e88d9643d218be0e0}
\pessHexLine{c4203b040529890d06458a158f7a677a771acf74cf76cfac6d21240e5194dc10127042e1100990728773f827fb4b78fd31bbdef5da212491bcf3515d5df5aaeabd1e51d54a37b42d59796a84493e970d1f73bddfe8366b5acd23e10dee08d3282d3256ce4d2a56967b2ccf79bec6e89ecadb92e95d2dc602beef3173642ef67587b3bc14925b77428e5f6fb8cfaabae43a8aae6dbc439f89139e53568abac62f}
\pessHexLine{3fc9b83164b28223044e235596ea98e77d5292464c94c8aa4fc3536a0a4e39978653a3052bf13a1a22567d4ab50f23a15d599ed254183184a35af3913821267312b26e1b2ab91c3785a1ac500a5eb880470db79a9b429579421bd722c92a6e6a9671dabbbdbfbf8c9df317a99a4b5a49efabcec7ea8b9d361ff366f5e9a72e0bf77747487fb15d8e015d535477d9b1df638fd5d85958e0027cb427a6aad9ce1c}
\pessHexLine{60a1623b9ac9acc022f2b575cea268ca809145219634a14d9a3dfea94707f7f943ae154d1e4551adc59435dca2aa34af48b35cb426b52b8ace7e333ca58266cf5ee0efe6962d44c1a6dc5ec661cd50b53287512fb97e8354c5c72c8aa49299aa80ba0b22e723fa4621f3fccb56525c9286efbbe8966e1f1b7fbc5b3702358f1f8846da0ce3f2ea55ddebe1fd5644f445cb64d3565f4b3152bada57e594eb04d1}
\pessHexLine{4b0b18e15f8cb621eb7ad2454665e26bde9bc78a6052dc0d0e87a5ca8e48864d3abb9ef7747e64128dc02d9421a828ea80f379a599d29a67cdf9e4628dbeced0e800f5e9f7c4664f9f5a177d76738297852dcee4e6e070398e9010ba60733942d4416299b191d977ab0b0f077493061f7e74657028afd8345d03ee88c690c44b60e95d0f36678f7fed5dfbc015d6b4bea5e2458d6caac8a487987f7771b77d7a}
\pessHexLine{f552057a00faadaf95dbdc237e4c2dcc9ffce836a075ce92632ec6053032e812586fbdef3b0a2b32258de330a571f7ea2f3c4d3366b821b41af939bfed9902801a91b7fc817386fbc9e69685d217c6250454065796527741c1adebdd3bae7bd7535492314b4be9d0cd95eba735dd74deb74b79a9c950da785727426ae23dcc4630837b9054c9d3063b184a299e8ffe2d4c8c32c2229b849aa4b6c3d391d068a7}
\pessHexLine{24e9b6d2c78c0ed0ee6967c531d267332c846f8e95f23b70de04ccae3cddb674307bf2438d8dabb6ecdf674d825fb47e553dba0122679925d9548d52a99a740c8a0d4bfdab7563d58dcd62b42c4d93efef6e720ad14b1c5a0ba45f8f99e1e8a93c80065c3cee97b108d0acad8e7548868490ad9053568a3cb04b6aff2f1badc9ac5bb3c8ccaadf066d23312173814841beac219565adc623dc09439667203456}
\pessHexLine{989493bc6ee6a8f284bf71c44fa34c290dc903819b3ef129103b460ec13ef7aa182a6b75b0d6ca02038d24c8946ea011ceb6044b79d93b47d75e3dedf47e5b793df88e6286abcf106965e73cd0db9cc1aa8e5c96c81ce6060a18bb653dfae7175a7ed2d17b894727c636dcbaa348728cb48c45728488046d7d6c831120b1178eb3edeaa27263ed6433f8487c169d42c55eff12340c4dec80faa95cdb4b756b8a}
\pessHexLine{550e8b4f4cd2b0234864a71e78d029877b9b6b55af7d1b18dd46dfbae8d76689bee027fb3e97c0a8c9f5fe7f361d9cd5a5907a37606f50c5b8a8acee544e6b7cdc67f4a67a4b8d5934968594d92a9c119930e1af5ec66d727df6ecb73619b8b7abe7dc04c385de6604337a178eb62e3319589325715a13c525eaf4f6cd59dac597b44f30d3c1eca23e8299e3f7d29e312ca96cf9b0ec71c3f94ead7ac93c750e}
\pessHexLine{9204f66ad830147bf6fc8fa2ea1793b29ff6c1abb3e77f5e984ea0dd341ca0d765757e94bac8dca8fd8f93c919a9b132536a2f6881831b2b2a5e5a4a54c82a8f55213cf13fa3f30fb52f26ceab39cf44ce11247a1bdde97a791918d32fa6019195e35c38ba80c135cd7efedb4a526f7e0334cfdc545ea37081139a8361ddb9c626376fbefe85d4d329fb5c570b7356c62e5be734cc89d4826e5e7b70ebc1bc98}
\pessHexLine{3ac8856cf08dd052e1ee5c510dbe8a50fd21ea6a5bc4b2b8fdb527f78b3dc3dcf2cb398313e35ffa8f8950ec2e4d91bb5d17b591bccf279775ab11635b3033df7f5dbb168b136aec9241b69eda6c29240f3b7d9262a768714a8b1f62cb04327b8b990687acb4bb14a3d17bf6689154b53337f84c63f822c59a83f53ce44e4b995d6bdaaa0f1b7f131c3ea2d6a9339f4498de0bbf3dff05504b03041400000008}
\pessHexLine{0000002100f5abe0a9070a0000a61a000025000000486973746f726963616c2f496e7465676572536d616c6c5265736f75726365732e6c65616ebd59dd6edbc815bed7534caf42ca8ad656168b851307a8b32eb668ba70d75b2cb0812d8cc891383539437148d3725b601b1441f6ae28dacb627b51a0ed13f4be8fa227e97766863fa2e5248b029b1f4be49c39ffe73b67c632cb7551b2cfa5297521239e4e7f}
\pessHexLine{ae4ab112c545c6d3f4cb4a8d461f3dfe09bb28759e4bb562a530a5615cc56ca12b151bb6d4052b13c196f256c42cd37195f282996a51e8aa944a30bda4f591746c9921be8f63c8e32a126c51e02399b253c7ad32c272832e2ba978caa4caab92a542ad4a503dfe68a478264cceb1f5fcece262575b61745544c28c742e14f34b9f0b1ea750e4b48a57a21cbefd2a298449741a0f173e13ca08c7e85cdee8f2a7}
\pessHexLine{11181bf642aba810a55b66e73c8e45ecbf439df342ebe5f4331995522b5e6cc8798fd9573028d5f563716b59f0227b6458217e232c19cb0b11c3f3a5605122a26b631d907359301e9515ecda80b8ac0a25e2d162c324fcaf8b58127f16b7a2a6568cb88563852aa5759de594f29a459cbe57862d848d2038d5b24c102166042fa28442ab6f101e926b28661937d7c6791c26eb0c61e08b54b0582ca157247230}
\pessHexLine{61410d5ac38ed94b8865db3ffe3564c19ac57861bfbffa427c230acdd69723863f4182051ba90b588a44115397771b063ed81762fd54eb941d9f6043c6cb28617c5922bc3ccb21db4983d85d26352d60f3e0f5b97b6d45b3e1625ef84dc97486ff478cfc01d2df31982bd8c973b6e4291280de189d0976bba197b188642c5870bb991ee1afcbcb93daf86f6cfbf69fccaecd9a35dd5ff3ba8062f68eddb30776}
\pessHexLine{5bcedbeffe4e243d6e48601957020e0c96559afe426cbca3883c3c79d7f22c0c472324892e44d646752e97cb0f8fec0745d56ada668d634ddc1276c2ca02ca6ddffc65c0e386a77297f4f8842d36e054a925d56bcb6ecf3e5045dc08f3a365cfb3a7cf999159ce5e59f9e7a8a2cbd1282fe40dd575e3e1852ddab9a93272a6699c79cc02b7f2b590aba4247b4d3825aa037c3d61ebf1eccab4e64b15570e380c}
\pessHexLine{5b09250a08bca3fa5d77397c47b1396954da617ee952ba8a22ec9708c0736ba2a5d40a58b34b3ea1f8932ef3482b33c9753da7bdaea0137e235c60c028988dd7ce5d2a250ea4cb3d0f34b8ee7c50df4b30ef91009048dfdf7ecbeaeddbb7b599d4cfd64d1ea15e68f7f6bb7fb0b674c6eb3dfe01fbaeaa65da38c43e93358c1349e7835d73961538b0a4a66da44e8d286dbc4793fa320c7b7b386d2222de1285}
\pessHexLine{43b75a473a6d9d2f773dfb05a787289a6755eabc0bd45971d7415e3a0ca0b67b8dfa5dc8a625faeeea3b854f308038b52552a88af0890683ee6cb1bc8983a398c73243ef92e48b40b1cefdc3c040185eb4de86eb55e8219d36add93336bb6a97df13bfc0ab47e810b6f08668cec6eae0c802dd2e097c3435f24eb4444fda603bf79bbe721d6907ac20b7fec5ca1ce59ba17ee9392de765ade736a945ba6cf8e1}
\pessHexLine{d919dcb3c9c9be520d2bda930abbb5a042b17177dd21a4d8b4baa57ddd865c060a806a5a6220325e8596c9fa91f5726f77b27e90d83cda55bde7bb0fd43f488c670d0e61c7185587ed3b356c211ed16e899082363a1dd4ad07b1694817dbd77f68d441d2933af8208fc1de1ed1eb7d44f0080c259c47f2a28544683878faef7f5851b3573ebd9dd0cba7be94ec32cf7354e3201b6c5e761bbbd204b550f10413}
\pessHexLine{62ed32ef441d50fec15996a70544ec693e5de52a5d647355651d42e408c9a1ad12e71dd4a836b29437b2dc0c31930afe5ca71ba5331ae3224cc625e17ba4c572292389f1ce4edd0b4d9010c7050d9525cfd1eee07b81296e332a442e4a492838c1cc076a3756638ecb008c4b4eee62483d566abbb070c3b1b8cd31fda8d262054d7a71c1eb9e2e816a7b164d6829b6d894b095eb5f2c6840f5ef9ee01dfa02fd}
\pessHexLine{3b3a3cc48f83849be4a586c299250cc741767014e20f1b3b70f878fce9e1f8c9ec90c86b19c3444f79351b2faae85a942f78eedfb9cde3e0938f4904540051889fa37b3807337e4c88233fdc91137a38d62eb84926d5d13553ecce33b4abd65352218246d803912b2f481b33638718d36ec09716178382c7b232e418d0a27795eda9a693d08c32040483b02af09f5db91c38a5f0a91660e3b683e1c1ec37cb0c}
\pessHexLine{d3c0ec4903b2fc9c5efcdf010633bd2839727dfbfdbf9274922cb6dfffbbd3aadfd494051f4231208687a928e16a253a3f923f30fc222e697f75a7e958638864d1e21c4dbdc3207a5e5025c8a422ac4ac5b26473360f3d9e5a199601c20c0ef7831d0c998696eb3bcba78d56abff907c4fd660ef5014b1226173cbcacfd90d0ffb6e05b85d158d0d9446249b3ee711a2a6f6096aa889e018e33e32eec543b456}
\pessHexLine{fcf9783719311474067aad5a36e7ac4b1a9b4e7bf4a413dd313bf23d7098e7d40b40e1db2145abdf0c5b5b231b5732d5c712f634610d8807b28f78b80f849da406435becd8489d66fbe64fcd26124e531f65581cb59d4f77834baff305bbcf4ed4eca1d7c82f40ab654a85ccfd2cba5bff936c42c934399f344cb8313aba6495a1be438a8cdc4dc8af2aaeca2afbb5926829d9854ee9caa0bbf8e8dd22fdd25d}
\pessHexLine{04bdd0a6741dcd6f65b52eae2738dbdfca8c6683ca9516b23fd28928a8b7b97b8642f0d8d69c6d686c55a1cb4d46524569159356f8a68b4244a55b0232d68970371eb1bd8fc1f93d5d70e4775ee81b44d2d8430f487706e1b5538bb2d7b0df2a96352de2f73b675c0cf8ec679296b76ffeccbe8175cc1f767ce370e7111536ede2d9ec2aeb77836b9bc2bd4468574e2d4a5e35b5e8868660701be58eb0c5d475}
\pessHexLine{8182929dd34e68fa3757b3c0c7eb83d9b16d66630ff52c38fae4c9a7849dc74477750d9c4788e54dc38fc233b5576cfd266f5f5c208a82f2b5bd69a056b740abb3fe6e8ec2ec746217727b5970f86c31f1b2c9b4339fbf2490cecf67b722aa6828f176b843d6bcf52d4e5ab310862d889de77336fd1a19e30032b8af3c2f4b91e5b6fa1f64d678a9bd31399b5ed00de23ea676e1bd2e39ec3123eb93497036ad}
\pessHexLine{0c07f226c0044ae02f297f4f0ef737d28732e27e6bc9fca1c752fba6e206f6e974a711daba123c4a7c337c28817cdce64573590a172165835e068616ffba01d527fafb8f0dc3a6d782a734d675c7ace7476759dfb17e32f608dfad74f3fbde61df1ea4f46ad61ca52c8e923bdcad939df7e9d16175efd44eeda8298da067bd6b135450b6b30e6ddebefed69add4cf998b8921e5743f58fe8a753b32e4a3bfef6}
\pessHexLine{9deb07502bd58bead567d7e71acd839615292197cb703a6b2efebcf184d834d903efafed41a4692649ee29f3ca24803860b17b16b7380150d6ecc479424635e710f6caace74a2b25562c68150c2f915ebd630dddd5fe4048f10efea138b4e31a9f22efe5e1c9db69a0716aaf9f36edbe97ee7bd31fc966bd36cf746c5dc9063ddfd5038a77d6d0ef91459c076ce0c3f08334006c346744cb5eaa12dd6981a1b4}
\pessHexLine{85cbde5c5c4f1233490a8f06040cbba46d0a80b2c5c0bd203d6f10399cda5fbc4075a591e7cdd56857b2ef47d2a73e167447322f96a9d37034c221fb5dbfcff91f504b030414000000080000002100719debc336050000130c00001f000000486973746f726963616c2f496e7465676572536d616c6c52756e2e6c65616eb556cf8fdb4414befbaf789c7042d6db4da12a4b1769971f6a050a2bc289aab526f6}
\pessHexLine{241ed69e7167c69b8d10528510a25724c40995432540e2cebdfc27f94bf8ded84eb2dbd2a50714c919cfbc5ff3def7be6755d5c67a3ad6a25c39e5927bdacb85b4d34a94e5692974a45a81bbca79635526cacb2256ced54514edefbd415f14921c6feee510163a93242f6a695525b527ec58ef4878f29083a985824f6ab483799993d275e393888de42b91ab8cea607b4495c99bb27123ca84b52b123a272b7d}
\pessHexLine{6335b47a3b7b4ae7f2827299995c5a1256b29be85c948d7494990ac6213e5bd1d50b2695389309eded475a54d2d502619f7e349d5ebae6e78d8e4c2df546dbdb264308b2dff8446e2c9f4a5b355e786536e277a5c84ba5e549932fa4bf6ca98f833e94dac913d52d8ecb05eee68bea53b18c22319b59794e4198bed67448ebef7efa866281d5c750d1b4fefe47de1bd0e15144b42940bc946a5120ef71976631}
\pessHexLine{203d7838a6f5936714c7e387b310d28982883e6403783c83c070fc5047117268acac6889f49a656aceae711e177c7c730ceb1a6f010dd868e386eb43c446747b784d7c213a0480cba064d029a5a74970fc8cf738b67673babbb97b97eefc984faef106d1429c4bd21cfb0db89eb47e2977003fdd9f3c788f6ae39457e7caaf7ae9c2f1c5da3c8edba4c5ef0ef5fecd71570382d2322d65ca7f96fdaebf7d0ccf}
\pessHexLine{8559527c1034da7b06573253b944cab677605553e63b01ce167079ebede1b4ab5f88131d99056f3b0758c65783e2a2b7d75a64462f6cd049b776ae407583f0a4e876d236342a741f8fab10cf71e713be877de2386f828c2e57743fd47e743c9a8e26a389f049269ce7946c5fcc1ccb07d438a5172d81c0c16c95224c6fc51b3413f9c6e323f6503565ea64394f4b9ff66baede8ee0cc34a0894e1689e43f334f}
\pessHexLine{b5d15a2eda6a703a35df252b845e489a20fc3b14df1e1e0f86e1c95ce51e4140e3fa829bb1bb927b340af647ae7ac0d4b78736b8009aae90dfcce2af48682a4b99053ac8253a3f773043e7caa959891bb540ec80398a98dd98207326019ac3e04c6467a49839bdac6a16961722f30844cc3d739d66126db24c3a376f4a2a81afde35b39ad12dfd097697cb39d9465fdbc63536bdf12068f1d6c11df4db20e0e5}
\pessHexLine{dafe26d015c59fd5e1ba31cc3a20260ee607f4f7cf747967d0b50a776a1daa052e2641701f6f2907efbacdeda095bd073f13f9a5b486eae44cae92808af5d3dfdbb7ae5765a2e59beba77f406743a61f2013e1d4e8a46e5c41f18bc32c69e70e281f29e9edd7494f1dedce1c0ddaa5640ec18b151dbddf1d956aee4f85b2d84c0ef8311eb4203961cc70f9ac35368c31d7d461b8f2b8faca284cc9da623858af}
\pessHexLine{30b4cc3c00c1612aed8e3954322ac572848199954dce3d2385051abc740010d52267273d7246c1512e81944a694013839523845e8047cff000051ace5a20f57f03472bc5bcf4cb60ff66608d0eb714332843e137b5a6f50fbf050dc2ea3135237afe67dc2407eb27bf36c9984f298c77a861f768bb060173b02f31d91591e91f496d0647372e4d98d780e0eb22f07567d1256abd6e4eb3dd9e3783766db844fd}
\pessHexLine{04a8930ac476706b1802a813804edaffc0a8dda8ba11ac208e71b0047adf0ec301bbea4da127825716e3697387c6efdce2f88657e2df8ca250dec066293ef2529e06bdd79de0afd87a453238b8979035687a93d86267d6bdd8f49b167875e76359e2130e4b1e1f46bb302c0d27f5f95f6497741fd81bfd2beba41deaf15d112e4f4572d0aa8aba46ccaf526c0923ed7e45320e390475008a0d15cd36a55dbce8}
\pessHexLine{0b957387706740000b3cc6518449f4f20fdd7f00504b03041400000008000000210089ca8972780800008c19000021000000486973746f726963616c2f496e7465676572536f72744d656d6f72792e6c65616ec559cd8ee4b611bef753546e52774fafa76d5f26e80576370126486c2c3c1bec61d011d812d562962d764869d4dac4800f86b1f1c908e01730fc0eb9e751e6495245ea87526b26e31f2098c58c}
\pessHexLine{44b2feabbe2a6ac5e1a87401d7c2144a8b98c9d51ff282efb97e9d31c33fe307a5eb9978e8d04d86eb6f957e379b3dbbf80dfcf978e41a76aacc1303a9d250641c245241cca53420723870bde71786d8159cd8322db8019627b4cb599ccd8a4a5d1891f004764cb23cc60743722e3497ac102a87bf2a91afe03366de594223f6391c592d1543b94c738851858227337e3a4a118b42d6b0e352552bb87836cbd9}
\pessHexLine{819b238b39bcfefdcdcd94bdeac87368d6bf28f32fb851a58e51cdb1d9edc235678914397f59267b5e8c57df649aa30532718c49ea6bad54bafa9d88c91ea66b782dee54f12246216636bb43a7b09de4f0f71770056fea239f7f491ebe8057641830eb4feb61f218a4c41f6d8c556ed05bd6e3b94a38a81443200cdc7114615d6f3d90f0d4bd7d8e870c0428e90a5ec0fd37ff6a7ebf544a86b8f627e2e496bc}
\pessHexLine{c7fbafbf9f01fc036eb7cb08ff44cbdb2d6c9ec34776f174757532cbfaeaaa36b8884b0022059470829af221f725d332cab7a7c3c5257069f8683fb00c43a8cde2723643064af3833b13918d26e27f7bd08200b9a31ead21689255683d3fd3a1369be006a3fa4a99626577df8a22a3b7ee40b85ac3d5067635f2107952dad8d1d69ee75c3329de8b7c4fe22aa4b4bec88524c718ac1fb8ed452ea7056d2d0dc5}
\pessHexLine{107d856c45d639b093d673ff79fc3b0935b11259dd8a00c745e598464f658534585e45f3fc9f7f378a7ccef074292396244b916d1fdfaeb77e62ef549139a668f3b12c3037f81da68c482d9420bde4079e170e064c86b58e050f0513186c848219b7999ef3aaaf065516c8c9d5038bb53206e64cca39681e97da883b840b7c372b7883227051e904328ed58a80c47af80241a2344fb9e6084a5028ab1302e25e}
\pessHexLine{e44c4242940c510750415d77854658f7789d51967a294af5858936b3851365b870322bc9f33dfae6fe9f3fc2a52ba38f6cb558ef4ac49c03e566d09d5c5c86cfd6dda6a44ddc2bd83bacaf6e5937cb8956c766b9d71695958bc1ab5ec896bb6e1f9ae88e6ab6cb1aa2f70b4986abcb47b6356ecf0aae0fe8510a71b4ab7be3d19bb1e6cc6095d13ac62cda2b866dc5cb5c7262733c226397fe0299b9fdad47a8}
\pessHexLine{0e7ccf7a50216d1a4c21239e16ad73afe13e85e9612b4f0328d115dc76f44b98a4a222b2651189d421009803da31b375c54f2c26c6914e9b95a473c9740a04a34409a75362fa58c6b06432cb6fe831fae79dd09327b47722a7132328ffc5e9d3b147c531506729bbe9abc986c04f1fb9d4cba7a4904b1c9214672cdff39f5c36bf62bd50b23555f8289ff5e2513efef659fffb450a12ef8fe77d1993a6ce81ff}
\pessHexLine{b74a6f04cbc8a6a71b4e83aaab6b04e0419dd3a4d996ba2d125659b46d211f90948afa720406bbfa8fbca6d3683ffef6413cf874de17d74aaafd1a2b6cf171381f6527721c14b32b1c2b7d585a4ed6b94ae1aad00c1bfe30465185d36b64277558ada8ae3dd7b63ca23b26cba1630fecb80556a006f7dffe805439ceb738ac62c85c17a73e69876f377af26636a2ae68a774149bd03d20966542d3121e11daf5}
\pessHexLine{5873c451d936710c5bb3413488897606a8a8e999324dc5c9767e22475132c19e8ce311a768abd82693e99b2f3278e5c2db871327f7246cdb255a04698973dce6f9a9c7ba95290f5e63203522c96a9c2520c820714d9a7ab527004d45bf24e8f34d403ce681f52f4f6e88dc6d8d424bd88f64ced104f2945da4e806c6b46decc939811cd912542221b670ffe12b38dd7ff820cdb2b566930df594a6514f9e659a}
\pessHexLine{3f69ca8727cd8ed760a23c11493fb3b6a99a1077a7de0982066e43ff48615b09520614871ab27af3dc11d41d01dce2a41886e7a36aa78b4b538c6644dab8370ca2f7d6a4b05d68875053c6b14de879c3ba4576d753c9d97441b10902d9897c1004077e8806e189e8275ca152d9894acecb1cba2946e8557e8a5cee9fc10c82539ab609751659073a055e92df3af2f11574b52b05d60072758ca4697a022aba9e}
\pessHexLine{e38b11eff9623d15ee41b007971862347d8b9916bfec147cf812e3d261d7c61a4560127a3bc2eee0c8eed0896cedf49f30fb1da21d1ea1f8736bbef5bce57b75fff58f6daa3ceaaf46091fbbfbcc7ac0d2c753c96b6e16105fd285a6c740023ac433076ea990d887081909f970d9de7e0abaf85328d12d79828fcb197de3703723ce345ef7c9d9035424a04d85c6a4a12f23409a709ef4281897c5dbe9e44ba0}
\pessHexLine{e8b06cd3e04f20aba5ae2c4022211ea84cb3232d3259a0935d374b9cef6c5fecf7f5d4beb4035f90abfc3dd7caa56a4b3adcd2cd960f5b8bfe459b85ccbba1aa7bead7ba645f3cb17e6445262160e0bd4ae628fc67115aadbbe247efb94c6e1aeda3de77d3641b283c499bb68cabce162c88a00d094a22a94d7d7f1ace71e38de6ed27a886415beadd0dc0a79f7923bfb7be1e447b0074b20bea20e283337a7c}
\pessHexLine{c6453d7f8f0c07c1c615ddae5c5b1dd673d9dbd436bc2a6b3231b24dc1faa668371371989cf1abd18c9f0c877c6f84f760e91cac25c82e27bab3f1ff3c6b06531bdcb661ddb6d73d6f9e580e5eba61c07b6a6a62ea8d1836379040f6d34b8ff58b407bcbda9c57caaf533d9e9f7e4aed782ef36f325eca5f536a079ebae65cc9ce84b07747e46ae7da76be76df4eaebb070e19ff50dc44eafe9bef30c5b6fea4}
\pessHexLine{dbc434db2db3d882bf0d075d925a57f7bcc2e18136447d20c2a53578702a384b67cf8411c7a9b3bd3b26985ffbb2c73b1de1763cc150f935d7a4bc9b55c67056f43be8274107bb40a2a3d7f39dc5a697a230904f415ea059224ad353850e03db5efe4424fc64befe8b2f6a306e779f1f8d51b65fbb492f188335de8ada9b534b2279e4fea405a64e205c524759f3993f3a32cd0e1c7b3ac9249402e7078454fb}
\pessHexLine{43832147d60ffdb7c37f01504b0304140000000800000021000fb779d32b0b00006021000026000000486973746f726963616c2f496e746567657253746f726167655363686564756c652e6c65616eed59516fdbc8117ed7afd8be9192a2b35527089cf31567e77c77a82f71ad2b0ad470088a5c891b93bbf492b4ac5c0fe84351a48f2d50f4f15efad0fe8efe13ff927eb3bba4284a729c6b1e1b2390bc3b3b}
\pessHexLine{3b3bf3edcc376b91e54a97ec1b51944a8b284c47dfca92cfb93e538bef78a6f4b2277689bce4b2e0a7a1d0e72a5d4a958930dd2dfc1d0f8b4af398e4774bbdd6622e64989ea8a22c7abdcf9efc829d54599586a5b8e54cf382eb5b7c57b2604ab25b518869cad9355f162376acca84452acb535e721693712c2c4b9ee565c14219f7c234655a55322e58162e21caef60c00b16b2c41882a150629314a67236ad}
\pessHexLine{6633aeb17256728df54b26642c6e455ce19879029111fb121a673810d3d0af323615b495e6d05de140315b88325155c9f230ba1672ceca8467d0532ab6503a86d14f3eebc930e30504383bff6a32a93d714e3bb808a89c4be6c62f2a79c10b55e98817ac1d084cd4bf7fc3c33815921f57f19c97ddd1ef13f8315169bca6b709664b8f89ad56731d66ec4469cd2372fd9711b62ed8b9b855a5fb3ec9e0db4994}
\pessHexLine{f0b84af99ada49a9aba844e09b01123d4f43b936409bb650643414113e62762ce6af73ae4304a8e8492529c2551952dc0b6b90153f49c3a2202cf50a5e062aa719c4f9ee82472f790e683cdddbdb6bcff1bb5c492e4b6100352a6bb7b0fdbdf141af17f39905d1245588ea0f921db2fb3ffdfd47e685f8762a2493ecfecf7fa3319f79498ec1529561cac2c1fee7e3371283ba024eadecd8c8d62e8abf0f7384}
\pessHexLine{0fc0cb7d7678d463ecfefd5f9918320fd8650b2c3a629e43b709ccaf81702b3ea2880aacb0ff483e27f1dcc5496279333bee03912761cef2d13efe8f07669fb743f3718dedac896f9960d7fe2883a039f159b80468cd562fd99edff5c569182118ec870b9cedfb65cefb3fb2cb139565139e094d28bfb8621eb9ebc21dce93837dbfefc196afee7278b920f74be6213a67881cb9aaf93a18f735cf7958ba5d56}
\pessHexLine{33fd966d6e52c2365c29a571abcc6c509081c1946ef9cf089971dc63c366845b08a16166d6deffe59f9bee92fdf19ba9b990c7942524056dbaecd9109ed16ff549ddd884c6d6d7b899539ad9e20d377d41d36b4e3c7333c766d34e18ceccb49a96210e7cffd3bf64950d639115f73ffd9bc41d0c030c6147937ae9a4589284c8c9b89acc13ce5dbb309b72392f93da67d696c7a3fc218c7711ce7e16c44dc4bc}
\pessHexLine{6360efa27feaf7274d6c10e002c50ac526b5bf7e8ce52b9726e930993a7f926b59c0bc33d41c120e32803760c282cff8b414d1352f0983cdf1bcf6d97d9cb53330c6098e8de1ce315edea4d3606a014772252a55c1bc57613942590d1057fa40d54d4a320a3571361391405a0c3225155605ee27495932f55b566aed7056408d516f65561248afcc7b5b5f25849f791f95784c582efade697fe2b742c250a7d3}
\pessHexLine{a84972811123c5410d43027f292c4f30e71eb2d3b5a8da7f619ea74b5a81aa302aaa8cdc818f96044ab556ec9a05adb10885b9601c7badce600a7d4be60f4cd2e18fbe4095c11564e4ef775c2bf254b02657a88cb36a2569d3586a1ce1f258d5f2ab3db0bddeed13b69dc408b21df70434b523ea5aaf4236251245e8def00af38ac323375a4971ebb3198af65bb2e60b13e9b7161bcd7d61972d1d110c2d876e}
\pessHexLine{200a751c900e1a285141ecc84cc8a12cc8327e43065e81be19838c5eeb1e83dc308ec9287c345785c41cbab19a79f002952232a99233aaeaab84dc6b01680b781ecc61c36e9ad8f413b94558b7507214bd3a660f6bee7b2dcd1b91b476ba42da15dc1157e9a04c7b9bf837d71e4c49456c34f247c532cb88673f61af29649963e9ac0cf59cfc4ab866b7615a01f2700e8a2d43184081898c830b2359217e8638}
\pessHexLine{2367704de5185391bae5e0d3a952f9887d0b3d9a83044a28cec2e21a74189c993878095be744af89cb2960bd5e6a9871389d6a7ecb2e405ccfd49c38c58dade8a8dec8368a3224a5513b64529f89e06faa509655f65b29664a67139542e3688e23147525671e0a6baaa26ba2218b6230504553a5ea2fa6f493be6707f4d5b8f2b5a58ede3988803e16ba4ce270393a15ba285fea7081094a839e0e6351c17945}
\pessHexLine{a3937907a09ffdc5aee9fffcc36c75e3c8561d07cb2cda07bf7cc57f8f44c26eaeb6f9c04b62ca4b1dfd80ce6a2fcb7152f8f3b0f12ce937ca9c17a9cac526bb7734b5a94921f82dff1db53164891318458952e89e62404bbce34e3e0da73c355573e585d8cd853ab3f5f4d344cd6935250f5ab7749fa34809e95a23d8718393c26b0fa886ca5f9a425c0cc8d8feb383be37ee4f06077d7baec1737f50137847}
\pessHexLine{3e3ce360819c688a9b4739c17b078f3f0c9c780d27710b16c8260dffa04ce550e0650a8e311162ef46fbf8c15d353901aca3beed9207ef8c30120aaacd3cc42ea00fb4860abb5d073a01cbcaa53f72e23ef8ca835b5e5e3d6ecb984722e61fb7e7b89faa8565031698abad101ee79c1b0c8ecd104d8efd9a37ac5fa18fee5676f171837783d483bdbe77864c3cd8df43361ebf79beef06de8cfdc1536a78c67d}
\pessHexLine{3918fb0629077db370405f4d68cf4426b0833f783e681d734b47539f60ada979742eb0f7fcc3f90032a470eff31bb76466ae0ebb4147d4bd09d49f92ab3ae3d057f74e459ee27087abbd8e32215bf901ab56ca70a95acd8d5faba00701dac4ecbfb90e5e669fb3f1d36768a824b97f4d0942e0ba384e47bf7fffc7bbfbf7efadbdc33b1cf2a1dc6756aee7de669a9204adc4616b8a8dacb02bbfac1e33469c10}
\pessHexLine{2a071d3ca29ffd64fda0616cdd1cddcedfc923f2f0ab4f9f843fe2c6346dedc685a81bcd8440b90fef4f6aca03d2499427570b93535ab9a65e23e4d90ebc1a07e3b7ba21a2b586b95e9e0daddfaf5eb864d91840a06cd612c15c409aba38ab35403bc1656c58abd9f845ab79649749adb0d6b728526e6f0a5823d48254c4318f0d3b1ce5e67b63382a0049b55821bbdc14bfaa55bf6cf49a2a5cdb6cf81f0d18}
\pessHexLine{aa8a4f6343d314ae3dc8d56f8c4e75bbfda72bd1184609c1640c401b6d686d81d45431b0b1c984adceabe59157c30fa36dd876304ae9daef307bce8774285ccc71502e1481e16ad5cd24e6662003d181533e2bbb48d8c84166adeb180ccabb41031f16d201617dade14494fe5c1b4257c56d6d1939f876a386dc63af1f256357124c8c4e948cc096f9b986c70b744679002542e6d40fd246adc0bad0d984d740}
\pessHexLine{d87ad72a05e8e620d673dd6c6d73c0b12926876cc5616c83b1a54af9ab67854ef7e5ced57d4d308e3ed8310ce5383d18eff3b6f1d67cb23eacc1e116e3925fb1aaa042bd4ddf5683912b9ae3a21a9257bdce2338b807dc1ba075ab72842e61fb2eb4c030e592d77a24249a9c59ea5b54470981adeec3289f25dd7c96987c869e6cf094724051ae5caea9c939fcd0ba95ee1db972d518daa03687bc85f2361fef}
\pessHexLine{f270a3796c99c8da4388595e35743e58287d1dd8bf46785bc83c5b8398590284497834d4d429daf16a885edf1e7a9814572ebd7ffd3f326087c1ff33e09d0c78eb9becabe6dd6db32ff97afda9cd3636e625a9fdde669fc9b6bd08cd0f8fa8b3a99f4ed0281f7dc11a0dbf0a3a2f32041d9b61edbbda5bf716b67a5173d6ad9ed33efc90e69ed0deadcb74f3c49868df62fd5dcdd1ba1b5bbfa89059f66a0928}
\pessHexLine{f1470f6e1d3a17fb4d4a31f474dbcbcfd617b2ce53d0277e1e832db559443b1f6a798b60f5246c9f6b95ed7ebdb50a483cd7f2a697eee2d2e28bb0e40f29dfe0bbab94f9295a70a0b3b122b416b58f7d02e8d4f32dd13ad3fd9cc2d26c9714bdd673f6619d457724dac16641ddd9feadffa1a19b448bdb61ab5437d42e0f979b4f7e3b1ef4711fa5f6c9ee7ab546f9a3e580cd07fe14200d6370217ca0d1f998}
\pessHexLine{280ecc415fb9079447bad11f780fbeadace7b05edd98d5f11b3cbe173ff51191de66244895f39601db1031189227af7a3d107efabff34ff7ff05504b030414000000080000002100acdd2a0c180400007209000021000000486973746f726963616c2f496e7465676572546170654275646765742e6c65616ead56cd6edb4610bef329a637929219490e82c0a87388d32005e2d4900c3480610b4b71242e4cee}
\pessHexLine{d2bb4b5172905b50a0d7023de79243fb5a7a92ce2e97925cc8801b549044727ebe99f96676245e56521978c7b5918acf5891fc2c0c2e50fd2a9536674ce3b816017fccea3d530b7ca358a31fb79994ac28c6a865ad66a883e0d9d10f70d9486059a6506b30ac420d152ac8506804660c969549e03247d0ac44e0a2aa0dcc645931c5b5141a98c802d3a9975cf3b440b8c535691442ad31831ce98eecc81b0ed4}
\pessHexLine{9428fad810412a6bb2a21c65a30197a8d616098c8439e3858368a50a8d72725ce5acd6065269f236fd048e9e058292d1159b215cfc349974e55f92fe759d2dd004b2c26d2e13a3ea99a929c70734d5e2c1f345c1b68237969d3d833deef781df21cb0a2e7c4cb8209a3173be70218bb59025674510548a2f9941e27c0eda867248f049c0096cbefcf9194246776f893c019bdffeb0b208c2bc22a19186112fbd}
\pessHexLine{21fc08a31b110540af30b79ec7a3cdefdf8435d4f4e44a0016b59070724a9605e54420a750b25bea0f1062d87091c9662a6fedb3805c47de70a5ade5b9ccea82a95f145f70c18a73a66f75d24895d1d424d4aae40ec239f1c2e1f4158455d2205fe446033fd97cf9167558f716aa726c585cef49ca51acb042c30db79325e03ece1c15746787f508ced98a977509a22e539a523907d277e34ba34b1cb5936b14}
\pessHexLine{51ab410a3039d7edd8bac97024cf72a43a28faf770bc4f219fc31ed9140b856b8195efd1ee14fbbd75643b7e010b9bae8de15504e064830393f196cde848c3a731615fae2b8c3fc3d5992ccb09965c71b180f1358436a171b4eb7169e91ec5a237f482b4131c7b416305c3c1601087c3de711c96bd6114a75dbbd27a768bc6f57fd8f3562fe2268a436f4ab6de3477462f5bf1cd284e6f46a40947b17d0f5bfc}
\pessHexLine{3cf25e51043184cfe39783f87864611bebd106f339842f9e5b57e1d022fa0e0221855d3fb56176d15866aaed596a5b73f5f1daa6a1fc9edb1d35e83d60f1636017975458825b3cdf3d0faee5bba172cda579d84b2cc125f908aa777493ba6df09a1b3bd79467ba26ff9c2d119cd1c901b743c574ba1e1c5cee893d397ba5ef4251aaf4030157bb30fd3d56fa4f41eb9f51136807a35b6649c33393f71d34c043}
\pessHexLine{55dbce3356fdcb25673a7f2fb5be262fd5c0952dc6ded7622e8b6c4726897455704357812b63cfcce9abb6082fee14ba53fc87c5d619ff5fcbcdbe646a188dcde6eb5f79d1cfeffad3bec26cf3f5ef472390ba9e6136ad14cef9ea2921c0e753494dab9206a77d9cd348790b5c5133213cdccb76f34ebbd5dad5462484799118c5842db8401aedfc8e262f8b5ae1367af88199a4ac8b6981537b51364998b672}
\pessHexLine{92113ea9e60692c4e7ec5ab4ed8fcfce1d249f866d920ff324f856e6f13dbac7b556f7a824b9c3340890fe343cf227e01f504b0304140000000800000021003d6adeb82d0300004107000022000000486973746f726963616c2f496e74656765725469636b657441727261792e6c65616ea555cd6eda4010befb29a637538c43a29e686985d444add443a4e48610dad883d978bdebee2e0492e656f5012af59c}
\pessHexLine{6bfb5a3c496777ed909090438b8458afe7f7fb663e78552b6de1133756699e31917e96160bd4278ceb53ad0acdaa283ae8bd8211082e9169c89434562f32cb950435033b47b0ac46c055ad0ce66095bf533ae792e935e498a91cb549a3e325d2b34696cdc94e3359fa68684049f21758a1b489f396c0c07059082473f2324c00933930add93aaa9845cd99e0d7cc57516bb5e439029739ae28b22f9149dbbba2}
\pessHexLine{225cbedca4d03b8824abd0d42c43383d3e3b6b5b3de7598976e423ab9a523f03c19251be0baae6660403385fd7780b37391d37df7fdd46518e334a2a046616e22a5c7720263ce8dc7f57d179c62537737afc4258437cc225d0f5e6c74f687210c279070611d0272edb18cee0058f38ef961d72f906fd8465190cdf4393889ed2001dfaf765f7b0b5483df215b8f2660b092b77d996df5c872025c4abc180dc3a}
\pessHexLine{5144ac288d556b38c5afffd7ea4ea3b12beeb14b8bc69ed27c37b0a4374a37efa85ed7d0f2010ef10320ba5d173e55b313b271e18770b1a6143437cd3c9750a044ed468ba6cfa7b8e276ee11bc46ad5c60c3ab1ac64d5149c83ff1166641f625f03999f9cabda99262fd9cbd6b4c161a0efd99eac69585957fd05730e6f3bd46cb6df0f17d4753973df18faca631cea7cc18954dc274b6abb187b22d0d3ec120}
\pessHexLine{50507ad2f68eeaee1c129ed12e5b9e8f956901116869b309f79549ad0a3be7ee7d566fcb1dc46cccd32513930f6981f6236cee7ef7138ab6b9fb43ac95309e6cc7b169ec8571fca7de7c552d68ed7039ffe1cec08598cd2079de8253b2dd13c723514253e0b91ce902e2c751dc323ce076c7d8dd6f0d7814a877b2dc23adcac482a48f8150aa0663b1861905761aeb7530a157354d0235d348a99766d4414f65}
\pessHexLine{23a9579a5b841a9dbe07e5b698c2718852d5c49b537627f36651bbff0c0a485fe19438282c211000f352eb666ec651d0fd9600ffe3c02201cfdc0adfef56dfb17ee48f97ddc3b0bedef9b2fb66cbf5c5828b7c4aa25e3e0ada9896c337afcbeed1b35bfd6489f54c3c59594f5f0896d0f6bd055561c1a2887669ef1fc65f504b030414000000080000002100b668712b980700004d1500002400000048697374}
\pessHexLine{6f726963616c2f496e746567657254696d656f75744d656d6f72792e6c65616ebd584d6f1bc719bef3574c4fd92529da2484a070ea02951cc345d5c4200deb60288be1ee903be5eecc6667288a0a02a44610a4b7b640cfb9f4d0fe2dfe923eefcc2cb914495b70d14290c49d793f9ff77329cb4ad796bd92c6ea5aa6bc18fc5e593117f504cf7c2e26692eb265213af214e10ba18c9808bbac4ed38cb95abc91}
\pessHexLine{e94258739ac813fcaeaef9bad37972f62b762166ba168cb38c5430cbe72ce786d5d0552b91f5f1c988fa56302305fd4d6b6ed39c7195b1a9b639d375266a9175aa5a961043820d834806ea7a4df2fa8ed8e682497556d57a0e898615308d8483caf0c2d34895893bc87252bc100e5d53bdc445c66e450a6f06ec4d0e93182f0abde22a15061f8d66bcaa8a35d30aae5898a29776c0ce9e74142f85a9782ad8eb}
\pessHexLine{2f27930686d7f051fc5194ba5e777425146b305caab1307a5993d836f6b8689e5f099e1552898b653617768fea2597758b921e5f93c3bcdcd332b1f53205bec29f9a14ff327621e75f5702f0eada749456a92eaba5e5d302a8c373a99527bf2cb83114d38e1136d115dd307157692594959c1e073607c8b92e32367c3a3aef743231632e4221e3583466cfd8e6c77fc4ecd9731fda6b44d2b0f1c0c87bd18b1a}
\pessHexLine{9c888712cb0caa5a541c99328e074347d4e920a6c89dd24b4e8c179db870b515ec6b1eb3cd5ffec946dd0fab18915dd37587211b9176f9d6cc64a5eb45e223ea8d054d9a733517c7fc889cf857dce497dad881a790d63d0522f2c76a5712b13b2003219491918fe21ff51ea9a6106a6ef3de3086f87ac5de5d49477c2f9260c0cd174c9762cedb112bb4352c520d9cd1cae0237136f183b0cdcf7f6312c76f50}
\pessHexLine{be8aad4c9f45fbe196835b348134d71aa513d53c934bc3dc611cf79cb3fbf497c83ff400f142bacce3f57a806a47ea22ef84673c10338a0f52826c6f12e2a4071160c1c1ca047c007fc9efae70a8e05ecb388704b91752e8a0390e669c5a0453ddd13753579e17d2b1ec25138a0c80b4d03ac8d1ff0f5c27bdb0a22e0353637853079bf77fa6b3a315f721a3f744bc3f29e213fc709233838983e68b0efceeb8}
\pessHexLine{3fdbcc0e6670b2e1a5040d2a605926056c59962c32cf9e87d3a592b7319ba19d4a963cff2d454d86bad9fcf4d740542e0be2bb61dc32beeb048fcd9766b839a22042dc2189181fd89a2b145ef415f76a60a1ff37b32c61d1a1308fa11385448e632f2111dfb268ba66b55473a085a17bc65ec3176aef05a0660bb1ee63f4a5c532137ea656f9da3578586445595994b39fa668906759cd577ece766866620c12}
\pessHexLine{7323ace053513ce159e686ac9f98c4369377c2b8d1c9e86376b6921934d9b02fa45cc10e5179fda4614a85d30c6e85a902946af1273f8860bcb2b52e0af801d488c460cebac1eba62e75af3085ff20d61feb5eb09c553e27ddb0741876586b48b4769b81b803ae97bc62d56088df11ebb1f32ecc6d1d851a1d753150849564b24f846ef420337ae7dd88ba5418e6ee6818f77e1d77da3ebcf46de53b9a696fd6}
\pessHexLine{95e87ecfde5deab29c8852525cd9f8c6fb386e7974451e358d2c9c912a3a1e751757b294a4f0aa77fef4e9d3eeca3fe309a4c3cfc9a12fef2a8a22e10d32fcf48247bc31e8aa1b7da80bc23952e8bc691a73f028c1b6f0a1969c17273b72944ffd1deace0daf23fdba15fb6dfded6379b2459f826ee270dbe3093763bad9c725dc2ce866877438bda6d306ef7076e1f41f621eaedf86a0f9585dbb209dca5a3a}
\pessHexLine{7f41e7a703b35d6be0141b021ce71c351a84851a4da557e831896b1c99486526e286276d896e9745b02209a5699a5a68f8e01c948d1e540a745f749df6a8d2c55ae952f22299ca501ea187b9983e6c84b59ce7ae13a65acc663295583f93522b0dce24fc208df269bcb57db179ff43cbfc669376080da8b125294c53bbc46ba7d9aebb1365abb1a3f5a0f9994b32e3147377d21b52ab220bb6486a00f218e61e}
\pessHexLine{8568d19ac54b35a3dd7a8f77d124da76863aafa64b0a0f21be7f1efaaf67f1c9e844cf11bf79bd050cd16eb94b66f868b59782fb26790e8233818f8e4e01665e4b7a5f7333fabe4f40f4f3c94da3690545c72c3c0a08ecb8f65634501c63bd0e7e7df1c0a9d567d0e50ae9d10a7be7501935c5173b0c76498971477ed33feff7d1994ddc6c15b3f37652335762b4bdf0004dc38a4abc614b43ddfd98b49d31a8}
\pessHexLine{e26d821b6a9b07f304b6bf6dc2b6b72aed28fb6fb1203d8cd222edaf3edb46c84d2ed35add5acbb5ab85bcd8954812569e17d08bb4f7bc8d249b4bb35d793f3a0a097908c2f55b4c92bdf47b68b057d337453bb33896d983043d1ea211964b51193c341eb9f6e10cdef9f6b8b5a0f73f580a1ca811a6f3456fd41d775bb00097b681ffa50a277c0ff4d86da775d939041d5ef6d33eee6ef67616afebbb30e2bf}
\pessHexLine{6711366e5ab8a16bf3d3df9b318f01c6acb6b46bf686bf197da31ebc501243742b8d9c16be4a31d2b117b2bc8a4399f6f7877d748a9adc944716115a603fc5caf69ee17d253d3e420a58761fb96fe8a9e5d0b7f9e55fa9b27d73bff9e5df7417bc48324851c60592e41fbc437e1c20f7154b7beda2f118997bfaebbe00804d49094412e01323574fdf8df6be0ff994b7a756f369b1a33d1bdb0f0729afb384d8}
\pessHexLine{e9c062dbf52733a9faca50a98a6fa962dd2b57be7d5fca4fbd2f356b02d06dbf113554dc189db2c1201e987559223f84cae8f7e4d775ff01504b030414000000080000002100d7c1f028b90800003e17000020000000486973746f726963616c2f496e7465676572576f72644172656e612e6c65616ead584b6fe4c611becfafa89c42ee50f44aa758b10cac8d351c606d0bd6c2062268891eb2678612a749f1}
\pessHexLine{310f39be19c6fa1a20c8d13904c8e3e6df90bb7f847e49beaa66f321cd6837400ed2cc34ababbe7a7d5dec7455e4654d9fa7559d9769acb2f00fa6d60b5d5ec4a5aae3e5177a9597bbc9e483a3dfd05746d33cddea84f232498d2a77b4c1375265a97634cf4baa979aaa74d564b5323a6f2a08a60b486647a9299a9a32b5cb9b3a9cbc865c6ad23a55597aa7ea343794e57941aa28b449b00d96ee74995bfd85}
\pessHexLine{2e29d659862d754e45a95596e5b1aa75328955a1e2b4de85f422494a5d551a9be794a4d5750e69dea1cbb5ca2a327a0d35b0a7aa908e3e9818b5d215366b3a7f7971e1bcfe16f65e94daa8490e24e46251974d5c37a5760b9f6b9564a9d19f34c942d76ef57ca92a6d03e696be6eccd7baca9b32d6d564627213e72b0442cd32044ac7ecf96492e8393947c833744af73ffcc5a7d3339a37597681c4a8853ecf}
\pessHexLine{b39dc9578858a8e110197a46276f6602e093b486839ca423e2d04ad40086ca3c5f496294d9214df08b948d135692f6092fa58c446513764a95479b34a99754a85d96ab44c2c51859ad981a61f43ae8c60fabf44ed3947ef7cc33d3637f3251b359a9d7c4611deffa2c35e49dbce9541adfc9b689dc233e30d4098b4f23d16f1056f8e5894de38fb74d50a179a957241e46b3bc312360bd8f86ee7ffafbd30998}
\pessHexLine{d287cfccf443363adb4d883294c2f9bbd206b9a55a6bba81b161f660cd584dd498799e2583a7bfa77ca517ca6d95209ff62563a19ebcf1cea7c6efd010951bba2cf24d84fc5ec982deaab8a62f551da245a34c47f8909f591dd59b3c62e14a67f310d5e9f13a2f408c3fd0c8cb9a3cc04b749c26daa71bdf015a4a1df00686c63b0422fff3c3ba54a68af42d75cfa10e3b5b2f5dc0b192803a0af47eb6a3cbf3}
\pessHexLine{2b52352db16a5d9f1465ba46cb1317a2a5893f82202afaeed75f108bd7bb427f4fde1dbefefa8b6fd349f73ffe1905c2dc0419fef168f13f7fe53518f9133d0f4805b4a1b38fc953c1c697c59be971801fbc38b47987ec792a2c9a6a4977a8b08dd4ba43e84accee005bee85e8ddb8a2f314be3948acadab46499af7d0b2a28d1f1e8775fe0aa44d67a4dcd7e994f8332c7591a5cc8f10bea3fbb7ff103d8734}
\pessHexLine{9d40c5667ad3d54d6a92468809020b6d74c91c9d9a054ba36deaa54446d8196191945d0e145fc9e3aa8963ec4f979011eb7d9d60ed51ecfae2bcfff99f2831d6aada4a18e80e244aadbb11ab08c4612b12a9aaca63bb520130da3137917d168c031331be2b6a588c96e171d046e8b0e95ef8c456b4b482d4a67ffff3bf7aee9da72552c1348f438c4f20a6dafeb0d389e361108f1c973acef13506138106b032}
\pessHexLine{191fae9b32ad71a8e10c045bafb01d66eb25b4f281d951b33b11475c66c9d1b4558ed8b71c05e2e044f4fcd1ae4b4e4f2d590b173d6f1f24aa56fc7b543f2ccc9a3c9b14bd2aeaddb7288f4f9d5a3cf43b15e8ff53d1d355eed9835a655d16414760361797bccdc5dfebbaea7d01a057a0cc436159f3419764ab11e15f942fca85ed9d4c9b058e3e7d8ba406b2e164706ab830476d5686d1f6ba1c18db54037e}
\pessHexLine{762e8d8aab150f9817d919e1690b6ad8f870d57b7ebaef343becf9504a4270b2c787d6d5833e70a2ac0161f3070e714cc7d2c2eded163bd4605203fbb5fabf7744274509f029ff6a0f7b3eb70685a72ed310a7e5951d3b38d6efadc65b779a863dc04ac30a85288a698dcfb47a55ef098bd4551f94c730c5abb1ef94223ccfbb340f0ec5ff630e8f9d66e9a503a9dadf5b238b2d4ed75d4e4fc7709d032b84e5}
\pessHexLine{90bbf76fdf3e0d818d080acc302f33bd8a585b184eec58a26fedf98ec589a37e91d6b7513e67d9a8472f525da2184ff4ce9ab87eaa2aec74247e59450a1ead7d6cc2f134a7f4ec9a89d8a04a7456692ba958e5a08ddb2ee667812809ece0d9f98b620b30b6867a5b47e97c7e655b42e30d201921df769536e741f094b6b6df78a61b8cc7c3fe0004d0d936f0dad94d3a8f0737daba79ebbd263836684f2f175c}
\pessHexLine{0b2fb20901c86d0773040ed846d02c5fb5be6dad5eeeb3b32dc7ac9c67d6f92297f7b1a1f78749c03a29ed1a78b65bddc9fbc8edc8ff5ffcb668458966d26d25225623d160ac908533e78f1117237ef9aa9051c91bfac0d0514620002a846d3e1a52a7545685c981dd93e7c112566da9e10d51f7d968e3d5a7e360d4c6683d17e8d43f134be9b8742f47e2412b1dd8205f75b30cf0c44b1ddf80bd9c42bc1597}
\pessHexLine{f2be5e812db4ed018c370fee032cb26e38e197c8c3bd3a8a271873ec4ae1872b3ee36d0ffaa28faf2af4530ad7efa572de18e6ed8f69c8017df0c54af434f6c73cb37dc4339e85ab8659e13e9da5fceac920660c420ccd7aa16b90fe593b964a0ebd21336dc7cce4efa326b11bb0de60544881ad590e42c49add6f0664177a8a6d8be1e56a8622d02a5e9269f0bdc42fa6feccddcb0004e6a83a5d347cebe36e}
\pessHexLine{5df82a86675c9978bb72a8f462c59331a29acf511dba8faedc579cf2f2949799028727d7a9dc03c8931fffdd879d364b2082f375fe99e414c1406fb196963eb8d7b9d1411af2a1e7753b00b0ad01773000a6007e0dbafead7d9737cc0ca439492d9f53af109aa25819840187ac9b24598cddd7feb09eacdb55d45d4e7dc7619be13529eb03c0f5a5a637f07c34249433be2e9866e3f5b6be74a14a3e27ddce59}
\pessHexLine{3bb570b06ef0fdda058e23e8a25f72bddffff4b77e613638e1000f5390be75b380f0f863fff879bc5466811cdb589fcda6d7f20ca7fbb67f7b5fab32954baf07adc4b08c7b3707d425b3419dd7ac607afcd1c91b71be31552b7b22b217a0a5a4c974f25a1598c2152d0b8e8597e50b6e47b3fb42abaa4191bec202dffac80d1b57aad5e289854fb160379358c06eff41610995b3b7b1aaea572fd106edde88b5}
\pessHexLine{55edfdd158459f717bdb19b98eee7272d8bce38c0374ee890fa32d2013f044cb107b1f73e6c60749f408e260a6f2ecebe963967b17f2778d58f6a66e3fc4b5bff7c9754f8107c7b2836af79362ef6900ae907b8e50d80d07d8822f12b25d841914031b3ec07e18def9efc025f17f01504b0304140000000800000021003afc67db4f030000b206000023000000486973746f726963616c2f496e746567657257}
\pessHexLine{6f7273744361736552756e2e6c65616e9d55cb8ed44614ddfb2b2e3b5bf4f4849eddc01091210824245006c4020dadb27ddd2ea95c65aacadd744791b24008b648c00ac1028944ca07649dfc497f494e95dbf368cd10894dbb7cdfe7dce36ad9b4c67aba2b9d375616428def69cf33b677a4969e7fe974222f0bb92fececdb11478d502a4424bb3b57e8b19695b10d99ceb79d27c78dd05e168e60255f33c93e}
\pessHexLine{8b6a16a5929ac9b2eb941fc151a8ae947a16c3aa385a920bc754e0674c8f60f50b4385695a61a533da2152841e8a0b1fb3722b7451538724a3d532da6672ce9a162c67b57763dad94db468d8b5a2607af8f3d1d180e389b1ce1fa255c0625ae40c00bded0adf59a62dc4749bb5e39fe4e6704bcdc08caf9bfb62912422cf2dcfe9a19096524dfbb47ef92ea3fd0302e98e3da57892cee8df0f5b96a4e48a0e8d}
\pessHexLine{52d249a3e9d74dee6f940a9c620cad5fbdedeba52bd8620f94c2c99a163d12a2d5f81aaddf7cc67342ebd75f692e54c724a2fde0ccdb2449b4d181d3ce8b5c3185eeb6fbdfbe35fa90375e2894b94ad7e8064d9ec519809ed207ad0fc3a79bd1b27e2859511dcaee61a6375f500ffbd1b0f71e074fa4161583639bee71184b103aa308a259b993950c32ed6350323a5b2c2d8eb3adf7f1469e220baadda1079a}
\pessHexLine{78ce7649ad358d745c123639931ae8a40e8141480eb22157d45c760a11fca2652b1bd650605714cca54b16587fa8918b5c2ae99704792a16ced364776f44429714f0498d05c8925ab0e3a816733e97b4626ba250d1d5586e20796b83c4bf772791e274b2bf7ef931dbdd8bdcc7919da37420350b32898184d3efb41ad13f7f9dd121c4125b9d268cfb6f8a526740cc2a83ae7e0802cf9728d3e9caa83228092f}
\pessHexLine{ae052e3c35bff06179073763a3c13c381c1ca05500e905ab9f0e2c9c4a602b7733bde52adc2beb4f7f5c208ee9003c5649959f9a6aaa8d9fce1845b2d18fd3f5a73f378570555903d8b92837967eb843259c8b5760be3c340812a52ca2de2b70d39a88034927ba3b3f80e9820c501791d9c0ca667a937b81ad62f6d5a80a8123cd237e8e9902b397c8f81c33b18c5dd0d3987e9c9c67245f465ff83006268eaf}
\pessHexLine{93c68d3dd55d73067d8f7d79823d8ab486be56f15a598671025a7c1703581cd7efffa65bba1cf7d968c9cfb37ed5f8fbe8dbe27b1cd5c749c220e1d2ebf73f504b0304140000000800000021004cd15865ea1200007f4800001a000000486973746f726963616c2f4d61726b6572526561642e6c65616eed5ccd8ee34872beeb29d2a721abd99caa9ab6b1a8995aa3bba71bb38d99dedeaa81c798865a488929}
\pessHexLine{915514c9e28fa4eadd05f6b058acaf060c1fd7873dec3e81eff69bf493387e32c924454aaa9f59fbe0c1a0242533232323be888c884c76b4ccd2bc14df444599e6d14cc6fe5b59462b75a164308af8e1bb579797fecb7499c95979a9643e0b5f6dd4ac2aa334198d3e7ffa77e2d5069e88a29a16655452bb48e722cd832891f9ad4888a29845f9ac8aca42ccd35ccc645656b90a4429a7b112394c578cca304f}
\pessHexLine{ab4528ca5009a058c958cc785ab194f9b5ca3f2ba8a12a9527b25016d02d094495e84611c3320a0f1b6b5a3461b451c1d3a854b924e60a5a842fbe877968823c2aa0392a04fc95f9342a73e41b1fc56a3392f001eb0a5441d3e5aa945102dfe318a62e54ac66252c640deb85670b6041e5f0b41045064f24c8b5f0c5d3cf47895caa0216a358a0ef64a6f2ef685924ec519aa9447c8fe2f80148bdcbd3452e97}
\pessHexLine{4dc3af2a9994d552e8cfe7c8d41c34462bd28d2f632593972c67a6677a270ba272cd0cd8adbabb207e2ce517aa9ca419515fcacd859a7dadb232145f1c1f1f779e7d03e22ca74a82a44f8fe9bfd168053225cdfe7a2da093c8c599f8f4fb7ffbad78ff56fda8f254acc7e2d76fa0f1fbdb4c1dfd76340ad45cc820c87f8872259c109e244f4ec4a77ff9b358bac291f0fb759488c4d55f96e2ec5c7cfad35fa4}
\pessHexLine{bf92b137bd15a10488419bf4a3e2dbf24b912ed5427efad35f47a32c8f5612c001a84a73b5a45926899a94325fa872cf5c354ba190d0e33f841e15e25cd3db91105152c27242055f8987708d8f6669b2c89fe70ba4842c72875928930580965ace41301228ade101718bc6f494409985b7051a637c2b009c65348b32504cb2106b6005b005fca48922e654c1a8c4df8050e84588f0474027cad1d6962a17595a}
\pessHexLine{44d85c00bb645e3536891819084c1580c52e3c91a4a5501b300258461629862f2a689602108b9d227336f81d90abc49af4fe06c4082b14c2c11e30e60fff2a5e44e53fa99958bbe2bfff5d38886ee80c5fbbe3ce61a033af123111e73f171bff04a6b214e27a301d361aa5b8ae5fa6308dc713e2c86b1c19cdf1b3a3cc3ffe851a6b85825812712c540c6e05a95e03f98d7fea82652ec13e2ce046c9c8808925}
\pessHexLine{328992ab7da0052f458af9457205a24787e81871aecfce41144e7e769ec3c79bb373583b2eaf83b18db8b57186ab69418dd6fb11e6babba441461f61c9c7ae3d4150948f4affd43f69d18fd5fcb127e84e01e6f1f8539cba2d6b068c008c6ee12f5a33ce08cf649681f182130f7cb024f18f93fa0930802dd7f0757a3b99c1265600b3c05117a1d0e1bffe93775571fd251824ee83a4f5d6d0520f3538ee1d56}
\pessHexLine{af9fd7eaa7735c3e6a587787ad5e8af70c482f945e588e4555a0cba1a1805eadafeb6d878a9bf724ad4ad882c114d1a793e75f6b1368c4cb7e0005fc3c8fca70a9c0b3e9adc8e7f1247c0737de285601d3295d7f9606602e9d1d4a0f29a003d1ad5d055bdd092a0c6ce81c78f29145f8c1dea136ab2a99a771b09fa181898102ca0d5c2fa8fa3d05321370ec15b02ce4189eb2ece779ba041914138a1026a351}
\pessHexLine{4b6e87b8d4b64c071d6cff3aa6b280c0e6ee32addd133acb0dc8510bd96a75a6713abb7e4113c05e9c78a1e7d35682a45008b0ffe25023ef18f03905eedfc51084042f7030ad81b7f2dee18db78371551600ee2ed4a20032dbbb01a8baa7f18c19affd2f1399a4738801b8af150cd0880928c94c5bf64e5bef3766caa6e1c3870f42e3cdd9e6a69185d036c7e0997a82c4e12b0c671819e0f4d3c947d872bc2c}
\pessHexLine{57201764c033d48c75ead5e8f989bd9af702dddc43f7c05aef0fa0b425c06b5b0e9643b4fd9aea71895bd3d018edbfc4fb508d4d034b2061e7d88ddb7025a1bac1b5c0348e1f2539fe366ec432ea507990364ce6129631d68fd9aa9d7e40e194801fd72f6e97cbad7d809dad5970e3d34d6f78b835805af556831ee49f2166eb8f7a347fa4ac9fcec9b65c6d6f54e692d3dd61356d7ef3b5786f6d219e5ee484}
\pessHexLine{2339d8888c10585af59e0af8cee731670e38fed5720a41ec031d29a2bd5f768ac93fd48fb6dd3ff1bc377a6cf37dd6f667563c6949a11b4b22231c4eef581d32a269118671ad867d6212b56be576ef81bf12f237f1666c7217d809e07fcc30bae9ff42ea045d2808a73163c63a00f66cd702be4401415a59e6d18668a9a448f1e91a781651a092322a6f3153a759e04fdea4dd9c68a7ba20404c1a783c27711d}
\pessHexLine{2e674e2156d0725922eb4e1b2aeed003e36036601c836062a47c478bf4716197261f1bed305f86da9d11a897422ad62c3748d1d858b95b8d0456d4eaeb2a8e85baa9646c099ea805d0778635078a37b1b4e041ae328b2bcc2305ee5da2299e8c80a302f44725996829170a2b3015583104c679c4ea014558ca0aa26226d176128b10e9b81543292a47a93b4551bb14bb239adaa3b89f46750728efbcf6ce3b7b}
\pessHexLine{3a30d1120c03a5abfb500cf7eaa68a56834118cd60366c74d77795cd44dd8cebcd108399442d15ed94874dbfbd9089583579711df14c91cb1d61f0446a27f0602f6e6d5bd603b099316581d33afa87af2db032b241208f0a56cb66988f156cc17995708c3d189baf6aadea9864d364450d497bb1c6d49af4a6c1db84f53bb1d465760d56d966d4e79bc1573a69062bfc45027ea0e255d002dd7bfa5fe00df68f}
\pessHexLine{5928802ce2107eff46f853238b09ca42ef4a198a01a218fe598b3023786d0dda12208cdc163d8f9ca519384b4889a10f7ed77db0656541a2622cdc4b00ac7a901f8cd60ab74950ab513047d5b64088410ae1308cc2165eec94372ea0cc63a6bcf36a194c39293304a7861e8ed732ad29625b4b64f88851d3360523b81e7868c08114bec5d8c1e99111d670faa130f88496fb7eeca1d87eae3596666767b815e9}
\pessHexLine{46333195901c23652b7ed31db4fa8a1d1c1ea246331d52425d76ebfe7ebb4353190c6a6d1762a11295c336fd11b7df55a3ea248a6d3dcfb0100caba1a545213eb2721e3d9137c48117851ec376dca7307316e320a2cd29061d02801810fdece472520e97f2b1d6065ff679baf3512326678b3bf2e019da976b1b986687b4f4e81cb121e805676cdb7dbaeb7601ed59e8c17a438f20f980ab97e942c5f539c83e}
\pessHexLine{564f1ae1356c34e27b87b3d41b1d1076b71ece63b9b8a8f4ae79c0f8956b5909ad6250faf75808c99c6593e17c6d89333bedc7642b36c2e9b1d720c3eb1bde0bee522e168a7bdd61413b5289132e443fc3ce6fdc072a8ab9bbb7aaacc53d92c2ba6b2341d8321cd4605f27e3f35a45d7badb0e7d5abd40ab856287a94fb4f5c1eb4b99e7b72f410ea6fd45bab9c48cc3fce6435915e091ab12dd73f0e6bcb310}
\pessHexLine{37ddb3ce9bb170022db682bc0c3cb6023e6efbf1bb341037d01c9966976344ec6c25dd6f53889e33c8c49c8b68119622109108dd71d3c361bc8246d21cf2ecaf39b58254dc07fe3389b9b4f36dbafe3a5a6026c6c331e45ca027d45c0c7976108446bfda609ea7705dbfe4a3e0163f6d50b0b8b852dcee6650b1b7235b069690334482d3a716de04028826222c4172700fcbb23bf30cbe61ff4226d75a08c2b4}
\pessHexLine{b99c0fe8e908f2e70606dfdc4ef348e3aa3efbdf9ed1903234f219d2e8e0b248ab7c4636da437c4e76e4dc9c9d03268286bccbd13ad5175a7ed0ce11713e4ce9f173d39c60f623a77d9e498c90fd3fb2865bf019961879831e7964fbc70d2733adb9078977d413a70b3c84a71f3a0732bbd978b42531be5432a1742644997dfae3efc4952738bf0bc4155a339af3b1f80a0f0a0e102fa4afd7aad41e404bb1e6}
\pessHexLine{51e318e6fb01c373e740f1ba4253e58a41df6d12a409828bf0eec0254354abf74241bca9363edec6e159b52c897134253f873f7a05a676b16d7c41ba9451d27853c36ed8cb71cdb2d12fe799039200edd4958195565b836a6f48f990c6e73958738fe8409b61e31c40f52a09eadd03bff7dfe7f91bdff7d9bac073c81d1c2ef0bd04579f2bd0035ffad0699c5aa9a4c40b5720ca685aa19f9bde52e2d6baea35}
\pessHexLine{5473655a3d49add900b712ec493bc19e7082dd5710e5559a1cfe1e65359f16f7322d4a1f0b8cc40aa5c2c77c9e300544e053e1ac6bf33b1727a747cefac9c993675fd0a7fbe1d47d727ab4d6271000a0607bcce9f13f3c33bdeddc118433c1bd7a28f13759210a11faa00fa9995a8b2368f349d6b8b2423cb1e7d78f4d59fd829e14fb2a01ba54c1276934eff8a0a24072585120eb21de571f30a7cc7ce035d9}
\pessHexLine{5ef8c9f6624bbf883e2a3d929dc396f2f1f8016cbc4a4a04083090147a80de22ea491ae2ad03bf988ef8705f442b8004dbedaab3006bdd5b09d077a1a01b78d18c47ba3e0e6daff4a8ee6251b154ce639e9833344b20fd233b68e0e1fd55846ed900b5d6aa1b60272a1bd0ec5c7a0d39a9d5b04eb351e7241525824c4d908847bf8003fe056af297553c9141c0b0b0aec3fdb2738ca4bd520a369a0200d732be}
\pessHexLine{c6f3a6e6e2e8e5e573584f23783a72e21ba10ab705950305ac8ffce88bc6a37c4e368017e93814d0d35485e2dba8b0c1c0ec184854c98e83261afc8ac7de217fa2d0b61d7d5c288e0e0bede534510ef558ede08d06cb20bbb23eb783bc4eb2ce339173bac30a9ab4bcc52982face0b136d8b1f1a6ff9bff6e867472d7b1876850cdd06b964c1f712e96897cbdaa2d8e27ca2f9ee38b5ad417cefb859048e947c}
\pessHexLine{0702639c7dfd316a35fdb5cbb3d5b55fc87a9e8eb126319a27ee05fac68495617f2bd71ce57cad9242bd88f497e7f12225c383e78203b13a911ecec3759a7e40325e4747faca3a9e1caa7cf47f20476f32832b6f3b2ff82a741f3b89e7c358bccb6927793ab1e160f47f33cfd3f64a387c1d47d983f28c47c93456ad734e2b6f108f913898fbdd2b19470147f259cd9abe37d16c35b12ce81638dede2e9f2e95}
\pessHexLine{2cc087d1b969a960fbecdf8162b97e5e1ea2d3ab765e89b6e8f4776def4e5ab09ceed2a84333cf91ada35e4d3e5c833c471be0f588606090b86ab64092df81e58f8e0859f4fb66135735eefbdfa9f11b3a6130bc54a06343950679c36ab272dfdef9868e7338f5e62107c8e46c2f90a660dad467801b9e907a74c48d55af2b13751e2a6c7cd5c2ae715bcb394ccbba686d8b61eface79dd247778d454367978a}
\pessHexLine{5d1d63b4146d73e2eda4ef350d4bccb2f405bb71bb84de749265ba3497f02c4ca0d37a0e510e84ea81b0bd1038aca50c14d39173088bc981cda31c42187c1fa5a86633a502fd4616ee53fc1a975960c1a9158c6ec6e909e8ba57a28ac1405b46396264186f189cee82df411a858995465e6a90a7af16b4725c5c2d96638173248ebff5a3027219aed542d07df8c40e8f43d8f3da286627466e9198b3f16e61cb}
\pessHexLine{b50fda582208eab35a3c43e4cf47bbe089a387c0d98b493d9db7839e05465481c159c71ec774f8952c7271d2d471d3a66821befab275563d302181f135e2c9eb87b7651932cbd4303b84fe574989775bc12634cc29f5e4f4e5a986349b9c7e4570fb56e367c5a8d9cfb1863695b36beaab716ec5040390e7ebb33da0a71810c264501960bef9e5d6776118787b40d1c5794a8ae2c60d81ce4ea3562a7f873071}
\pessHexLine{0a3a246b76655740f059c532c7c01d2402dff5b94c03bfcdad7f827f4edbc78f7a7d0ce166b9bb416c98fabeee7f2f965a2ed690f21aa3da856dcbb1d28d64ac0963eef393d786bb25df7b9c64d6999e863ad5baccfb8700ce0033bb39213a4eb149dfccad0a15b46f6b7a60165582675e5376e8051e6065697c9ba4cb0846aa64a5626011df8dc5cd401b10955a307bce17db773be9c519a28b55eced7748fb}
\pessHexLine{ae46f75f00346b428a4325e335e664db258876c1f188cb8d9d22029d1116a5ca0cbb4ee92bac9c630e9d52bdab94d790409d7e5883611eb7de30d9d9d78f55b2c05a2ba48bf6d4a62e67bdecd1bb2a9fb8a2e1274f9e35dc73f12ee65aa87030af879c7e12ab097fcc4b6ec4641f1af9031a9f01cfae3871ed5773bab72e35627dc3d084e6ece7afa64347a4036b9881e859b075772a5ff631e858f57910ccbe}
\pessHexLine{17bd5ac0e8af025b3b0eecec381395528efaea1fd20b675eb81c6fbf27572c651c4f725dbe39bc08c17bf51d0a11c37704881238bd07d615f84af2defc88b00db3f9b0af49861da1b0ae821f7486ff8013fcadc21f4eff45cbd7eff48944c4686c5c234ff17d80bcee68e552e9e274c24705f0374bd71814b724704c0708fcf217bfc31596e63e7111a6eb76772228ce61140ca2b2f8b8fdbaf86bfd12c5b40a}
\pessHexLine{60cf7a8a81286f6a4a4278d9fee71380fd82616a7965f6c2237a3d03ad4c873800067c4b0f037d5ffcaa5239f2fc51e9900577057c71dcfa971a5812238010b87d2c917b7528c40e51d7a20aacade7fa2011804bb194b9ae54a89b4a2533fdca79db70780d135d99ff7ff3b9eb5d9887dd84b9cf5d98ee4d18a6f10229dc20a22e6953e8dc70a9fbadad9990dd1f10753e63af3ba811d18e7388bf3f7d76fab3}
\pessHexLine{9f1dbdf8f005ece8f649dbc9f1b3a3172e349e9cb64e0e6a4711d41bc0e86f2cf6870bfd41a2d41b73ca6fd1778e8748b275a7b75b3cf69ff4e8f06807c74cef6207bde650623f357d2c73874328c40a1fadbcdd3f7eeb10aa197dd1ac45516cd30e00867886fda099361bd8c288be9ad5337c57c583e1500375d7660a867c361c42b50cc13593e9775a1010266e847d692b067aeb2175faf3d9d81d0d2742ff}
\pessHexLine{03504b030414000000080000002100a0c34ef32c070000ff12000017000000486973746f726963616c2f4d6f64756c61722e6c65616ead584b8fd44610becfafa89c62c360d8098910c982786c040a900d4b1489d5c4eab17bc60d76b7edb677664091724068730c12b9217240ca43b927677ecafc925475dbed999d990da0ec4aacdd5daffeaaeaeb3222cb5559c12da12b558a88a5c18392c55c8dc73d61b7}
\pessHexLine{f6f70e0e827bac1247fc2063697a5dcdf6663caa2ba164af77fedc477057c575ca4a885459f2a8925c6b5012aa8403da9c08c952d06222790c42e675d5070611cb5b9928519acb5ec54629c72d199bd5bc149920a7202a5e32f2a661ac4ab3c9a2aa46a3632171f35c8e5e854601d051c231161ec0b9f33dc932ae7316717b847d96f3b209b5d753392771fc13c37531f93a271faad476e3062bcbf90d5572f8}
\pessHexLine{8a9792a73755c68484038c51a4a29aef976a2c520e3754860e2a84e420c775ab7c934bcdaf8be6e15a3a4110aa24bbc3a6706b3e2a45ece003139303bc17f3319e9b8fc5ec0e97932a01af80cbb078f6d287cbbb5004a99a0ce02cecf47a0802469735d2e148d532d6f0b40069157e002f21dd0bf005143ebee4f852e0cbe07b89c67a803f2b9e0a58fcf406b517c7bf3572deeabe6fb6362da3dee04c41118e}
\pessHexLine{e66898b62587c5ebdf3dac1a13739856e08de6a0323e61be1f0c20c9fb6076abd008689e8efb70355cbcfe034dd472acd2782540323c8543d2c9d534d47514590b599d8691cab2214af01926c3ada63cb47fc6150ca00b867ce1ea7244167a9e8d787c5bc67c064fb36524337ccc2c40081e7c89b9c5d7e77f9a2794db45df785e7c0b22a6ab3b7b90647d18d71242fc4d60f70a49067c8630444a4eca6be504}
\pessHexLine{3cda7fd4989324f3283862a90f894f289888848c45c4f569e178337cbbcbf463c84c9578ba1e695ec1cc0f32ec316fe950498607c5be3a621587b6821a17a1908ffee3d4b58ca86883dbf211763975a6d7c69758df26ff4256a58219cc8192c6f23c9d838d897c584d972b3c3b6e50a4dd2641b61e274253f3901736c8a20df3f01e7fc8d15f315c0386396c17cf5fa0f41bdf94fd2a6066c9d8b60911940854}
\pessHexLine{f54e000782307888fc8135efc38c5205bb461b737ffc332a2e8e8fa10304667db2233a2d875053dead6c9330134453e60d2cbace4284a60f4befc83bc8874307edd296292d28c7a9cb8280109f1386a026746c1bb6a0fea66866415e226595d51c04ca8de621962f45bf24ba8b7403f0f66f64f02c87c36468dfaccd272b8217ec096d5319681a9d27c38eb1da1b21cc9a5bc373d9f457b2b99ebecd34962276}
\pessHexLine{19795e2526b797984d6f95293d4b243a54e350f2f00939f5acf300c98b529ce47eb0e3acc464c476744b00582803b73f5de285174dc65b9577aaa92ede98d038fe11441f764c31c75445ad77348510c778e3c5dce9e42a37d8abd9beca115573b9c49dc97d34b983b0b572f3a670a9d674a2a666631751cd605caa0c6f44c9caf97dae555d46fcbac12c1899c530ef3c18d2a59f8e7891d015b1abf9b77a079c}
\pessHexLine{1b0bf081191a2ce5688fceb665520934ad2094530278c790bf05d12778f050961c08f8d9bc0f6fff5a66375c0a2817bfc2eada802ec5f604de661a40cd934ce023d6db8407ebc25851ad8fbd40d5158e50c1948b4982f86a6c3654238b177c178d37b8bc78f6ca3fff89a91fba2c69266b953b310b5633c5dc50ba0aec30f68066b16d60f941cc2a1668f1841bf33bcede5ef09d2a1f9b72696daf27624a2275}
\pessHexLine{3c314db5351b86115e2d9de89b9ac9aaceeed519c7399526ae76d673f3a1b3bac9a6b5d7123686fde9e0e2e0d22538836d999d25bc5efa06345cb9cf710ed6050ebfdd58131b2e5332a517bd95734ee70acb9ac585a6504fad6f1457a38ac64e1c2d709e488afd7eb25fe06cd0396e9b854c2679ebc0c277820c9af646d5776dee2edefd8f1bda3d69d3f23db1082a0e3f6f7800159c6ecb3c9b35db9be2fd79}
\pessHexLine{efffe25c1325b685b9234ee58eb0699e6d45eb9d3822ceb955c9a4ded069ae748d61fc30089b4fa7f730be32695f0d6978eec3a9fd1c9a8edde2a16fc23c1d80a96bee6d6186dd0c8f33423309ce61c4ec5d44858228da5bc38e2fdbdbda61a3eb9c3e44ad056b933a42f27ec20bebacb5d63ab2758852540a66fe467147e866d645b64d7ce45a3757e202336ced077a9e654bc9c3f4a127bbb04161e0fbeec8}
\pessHexLine{1f7a424bd0e1ca2ff59d9ba298a11e388c717aa2ef4d9cd4ca7808b51672d2baf8560afc40ce0e547ac44bfcda209b7415774ddd1e8760a179f066638de8e14a33064fed44e72fcf7944b1d421ef4cc296983653b109c2da3da251dcce81cbc6aaa4e43896e08cbc56f768cd11991b63ec98799aa13e91e2d0156172d47c7ed2f760355508d1d4aed0f75ba8b0b6201647f4300456590096e2d618777749ac07}
\pessHexLine{69bf89375d239d0dfad2f2d668b1b9f58cbe57d80bc972a5a9699a9a694847a7c4f28b5ffe41408bf65a9329b1b8c0abe8b0f11dda00ddc9a492924f36d049dfcd61a76b16d833ee5c6e71c3da9a8be59e30782e7558c4d2a80920b487ff6cb073f1e2c6cbd91bacded02d3e13f3f9e3acecd2ed6baf276c915e8f6339aeff3fd0bf504b030414000000080000002100cb463962700800009419000020000000}
\pessHexLine{486973746f726963616c2f4d6f64756c61724272616e63684c61772e6c65616ebd594b6fe4c611bef357546e64cca522e5a6f526d885d74810d92b44060c44980c7ac8e6b02392cde926e7e1cd02066c18eb5b1024c829700e06920572d953eece7d7f847e49aafac121e7212b4262485891ddd5d555f5d5932baa46aa167e21742b954859995cb22ce3d907bcd6fc799dca4cd4f340ec515d55ac2c5f283117}
\pessHexLine{352b83e0e4d18fe029a4b2aa641d435af0f4866720bbb6e95ac8a5825cd4a2e550c9ac2b9902be6eb81215af5b9de041c5893f9e689850412aeb96895a435b70685712a4bb072aa66f740cacce2067a2ec14871bce1b0da2d5205735344aced84c94a2dd1031327f7412d4ace2ba612987cbe75757c9475686678ad56971c15641201b5e83d1f899700f4fcb39deda161512c0c024702996b27d9aa65c6b5c47}
\pessHexLine{2daed03825bf62f4af0a02369b29be844fa5ca205c6938870bb41adc7ef9e708ce9fc0cbb55f792665092727b04e4a5ecfdb029ec04abbe7574180fab72820871572fa50d4eda6e1fb0ca1df3117ae345d12805f4e7437b3dbbfe65a641dff9055a2dc24a2465cb4210ff3ae86293cf9198c492a5e4d2d59b4554ab435e97d402f773dfcfb2ffe3108329e8342f3bd1c91bf827089af9e9711193e4260e9acf9}
\pessHexLine{8becc265729a2c5919c33239a3876860112dcbae15b2fe80a72263b372df2ee1025fedd37ab3c31eaf4303010c4e7bffba728c499105ac3746b3d906ba3a976506bb648f41d43957532f1885c12334a3717f9849c4b4f75c8b2bfa6e86428a3a35ca5b4fe68b8e598725c794b0304e4bc6b38c8e2b770e2f1a236f3856f0f6ab3ff63b033ba3dabf875ad69cd0a6bf6641cb8aa3aeb426722890e93173503cd6}
\pessHexLine{c676604f85b7dffc63bd494ee32239bdfde64d6c5fcff0f5cc2c44c04b0c1973558087a5e295556a4ae7a722cfef824e1e53303ae042462e6b3023aec47832422ed11c7fdabe86e4914bb4d1ebbf1f51d45318ec91ad4a99e61af9ac301f00ea486ac6c5da69bc898b0d3ee22fd25a52694847e6d69825e0dac837d931bb91dc5d820bfe9632569627a01853bb7d1c9d10c92343fcddbf8697c550c41484315c}
\pessHexLine{2a99257cdd92d563b8b289c12f4c1ec35c893abb83434fb283a4d057c6ae0fc2d1c2160e718b12c79160bb7dfd05da24dec287063a8e1cc5ba03ed2140dcc7ce48f8fee31197b898040172c7e287d9d224148adda6d305bc7cf706397d8286fef12bb8f6b9fadd9bc95de6baa00d74c1776f2ca02116b5dff1b4c56564378ced5d639a63e181c87755a1620d515cd8a4bf26950796efef5947914d659f60fdd5}
\pessHexLine{9dad75544d4168acdc2c6d4b930bec9acc61ceeb4ed41c5731538b0c1c2357cf6d11f64e4376997aa63fb07d0cb9bf3b340819cd2fbcc411bad94562d4da9ac8f9a04b7cbd91eee991db3c9296c8979a27ca292bb876824ca9174adb98c489f77a0f14a67114e4aeae12d90d94921e14d72d3665686eba44d67305a7f884f26370c31a1f8db7ca1af1b91ec6ecc4a2fcb1c43ae68043b8a0601a1aa9452b96dc}
\pessHexLine{b7702b2ee6458b7980cf99ca4a6e71271f303d029428c71eca9eeb0f8bf26e69b0a7672cc3e5effe7967caa7103ae81689d51f425b51c84d7ed287d4d46e4e3fe34a6227453faea92a4c52c19bc370a7ea254994202645949cb958fb650e7cc9d5a637fd237727b6dc4d834d3814a6fbde20066da7b03b662edafa1e83d08b03b3c88c6e0dba06574b6e3be99ed1b04976e1bc0f9e34d61d44eadb4318bebd03}
\pessHexLine{436bf88b9db4f4ee2d61849ea99805f3ed1d605a16564d64fafa73603106e8080d86b5fcebbf211ec4c6d70bcf9fdd3f4a8f270783a6242c653213d4b159ee11f9813f71d1c779c1306e3859c11decab1feaba9372f719ba34b37727bdb3dde3bd9a916f555dd4cbc77d05a472a5729f744c96e10bca25ac694a9a929a1723a87107d14557664095936a22ce630adf6aaf9cb43dfaa8feef0984fead3c767438}
\pessHexLine{f289e8ba980043116fb645c6c519ce8915db002bb5a444a63be44b9eeb673dbda966383465427172da98ce2d058e6638ff055b67f7e4d45cbb68c0551b5dba6bdca8b91b57c74240ffbf62201f39c65d19ad30cdcb39e4ae8b317f1e1e1cf976f37f101df95d517034089c5787bd5b6f85326195f78cfa4a266d8b3f6eec86ad9dc965608c95a0ab546edbb225021b06e484cc95433e814e9b9c7820e70dc37f}
\pessHexLine{5746eb58d6839f62c3d77255899a66bb749b9057ae0ae94e2d854fc3f623892fac2686f65daf41ffede5f8afa6dbb1573c00d190ee36de1a0dbf0e383f31e09c6e67a307f431b1516edbd30c7a69974c6223fec47e41a8b89af34b6a4c423673da9a57a7313d1ff884808cc3dd2f1ac808d80ce7d5231b548b3d0cfdb553d7c4a071e4f83bc64b87033e1d95ec95c583060ac3c7ec5b56a1b252c022c2cba343}
\pessHexLine{6821f2efbd2771bc4558b67630c40e0039a34f65342fb232662a9e95f14cc5355fc4379cc65222a438513cc70e9de8b048588bf70c0f992336ec26b19b3fef75c4dc3d39b435f55f3d30b7c3ac0492efe7533bde920bdd7ef58743a75005672b420dcfc6f7213cc31b4c85c1d56dcbec8dddd0f7bb5f217d4f60d2c6b492190d7f76119b2825fa2f4b722ffc321f80d71ff3df50dbb73838039612a3a820e2ec}
\pessHexLine{f6eb6ffbaf7bc86226bb3adb7ec63938b779f0fdf4664274e811a36fb089ea6a6703920f6f357744db4ec240b9db4dec32e1ba2bdb011f1651e46ea3611021a8ddb48ffdc5bd141de71c32cf2189b7e5e49e2afa60b01dcd81543ee869b0bd1e850d16c422d6c4c745cbf84a6c1a442e7836b8d7aae439d9a2838ca6f1364e8a49bc9740fc1d070d781feb8505e59bc5fb67bff54ee0096d8e690b44af205f3f}
\pessHexLine{070499a9cdf3b5e5ed7cff53d319e0fbe2fc09e69cdebfb045f8b637a5e575767efbe55fa3939f9aadef056c580dc65e31e92db403a5a6b729068948457b8029a0b2bd4251723ab69a9f2cef63b5e138d8abfc3d43e130ca06a3e111fd8f4f87a33178daffe0bd41c051c6c3ff1ff11f504b0304140000000800000021007f5c316d6b050000500f000023000000486973746f726963616c2f4d6f64756c6172}
\pessHexLine{4272616e6368526573756c742e6c65616edd57cd6edc3610beeb29a63709b1959fdeb676003b75910269e3c62902d44817b444598429524b525e3be821288222bd16696fbd15e8a5f7f69c07c843ec93f42325ada5f57ae116e8a587382b9133f3cdcc373f1255ad8da3c7c23a6d44c6647ac8f29ce747255e47e286d34fb9b27cafaaa5282ed75cfa42e78d6466df3095954fd8bcbf7278707494eec9535c73}
\pessHexLine{65f548e3ad154e68154577b73fa2a78a53212e788ebf4a384efca2e646545c39d28a18d54657c2e2bc6a0d9050d6c1064fe9736729d3ca192da342ea3959ce2db99293e1b69138d54578b4deb16dc325f386c9718b33a6f2fedccd35392398b469f41ccf8d3a537a8e8ba6e194f342640268b2ac3150a9e42530043960d3454adb7723c52a6e6b96f1d6df51309e053091aeb9a210c47dd1fd588605f1a24371}
\pessHexLine{aedd5e96716be99021084788a0e447ccff35adf86a9069909a28525a65886fe3d88984d33c0b613e67f0ccbf88e79626f40429a3c59b9f138a67542ebe7f4d15bb78c672d158faf00e17fcd94028c7abcf0038f677efdc4f68f1c34fab77ce9914fedee2ed6b125b3989c58fbfc5711db011acce92d4b1334e22c5cd24955c9dba32892284964a715a7a5870267e5a87fcc42f84533e0c739b2434d98d08185d}
\pessHexLine{56e2aec3d50159539b31152cb4aec01ac289fbdf91d5151249bb0faf052dad1b5bb64271dd181e4cc3505c348aa65ea2954d821e0495e31d7e1349eee81500d1c0b5e5c1be3ff02a8457113f42320c773ce42665a6b210ed40b6f18a571d99065b436fe0704222490b30f75032b53476e68d8d4dd8401458e9e28b1fb6a9522b5ef1418a83e20fef82a24d8109e5d0fedea73304c77096b74cbe7a1b45a8026d}
\pessHexLine{7815b238b54dcbdee32ff937dc689abdf4627993f19e1c6cf1f6eddc6eb19d193496b07bca71e23179c68c08d393c4038d0dc08b15822d7df2aa0273efed7c788787be6027f013f74e8462e6f2e02240031e2bf286bfe0008c2610cf26bbc0d212adb5f560b278f36b72f763822cf52ec581a657a919d54c97504f553ab9849646155ae6212878b268990eff2b7ee1c0484fe28e4f253be774aa75ee25afb1c1}
\pessHexLine{ea46e5ab740872664ec76b9337f57c5ee6218836c1c0cb20a7b4a9a6aaa97a3003281ba9ed1b265f0f721d65ff7d497486fe33c687803f0e79f2c1e5f9b49b2ad3dc6bbc29c13d893bc6f6685b5676983d053be60553fc82658ee2f569d2a1d1d971a66e5773640a498fd307496a2fab8a16bffc85a7fb2b952854d7621a54c1a09b527cc27c2dbeff0373e71485218fb46c42d36d2118f4c2e6aa166ec3fa74}
\pessHexLine{1e6a89e2ae6beededb5407b4f3c94362758d21ba3e343df470cf229f75bf2c6cd37373d9cef38a49b9ddd7b9cd4ae447fa3dc258b7e56fb4e3b9cde949d04fac70dc609f289890289276d0bb12fda0f418fd36d0af0296b7abc389d4d9190ac260b843182b83e1c4fa998d2500a3d686f1ef079901cf63c90b4726c46365d4623f191272cdd01df4cd2efa7ea7995c49a22179fd7d6bdc349b83fcc6b11ca0de}
\pessHexLine{b913b026374ce876f67ed530e59aea6b250af40f10e69c9bd407390c4e8f71e0f5c8517f86963ce0d28ad50db4ba6234723ded726dff6f11eec6dbb5213910eda7e50cc7b39d07df8ed48ef5dc3451af2159faf74f06eb64d98b0f7c857bbedf94f86bf10f81ee52bb61cc1e00c8efe19c02a4666b5dab5a2551d7b5426e0e36b4a3dc62a36e17f863a0f71cc0e783c5969fe12b064fefff2493318b9122f9d4}
\pessHexLine{69876e1cdf667d180142f784c37e0fa5d262812c5b87a1bb1b0908c5b2f16fae1c42d24b0be220af30b6ee2b2aed344d7d414e4307a4344d564c8ed6b35bd7e0eadc6bc9e22951e61da82e57741b70f820d1e8b22d3a606ba7c0a6ee02c8b5ff881c7be3e3d74f89cdf11bcb8d27e36d8310455ce5fedfcd5f767f03504b0304140000000800000021000d5ff9a0310d0000672e00001b000000486973746f72}
\pessHexLine{6963616c2f4d6f64756c6172436f73742e6c65616ecd5a4b8fdbc811beeb57744e21473257d23c7633ce0459cd7ae3817726f66803036bd85c8a6c0d1b4bb229b2390f070172080227970001720c0c0401b2f905b9e7a7cc2f495575936cbd67c6bb816dd892c8eaea7a75d55745a632aa12dee9e4d524112113692e0bc59e3f198fbdb340894b3e4e832419c9eb711e847c1b59155d70d53177e1023b0d549c}
\pessHexLine{8889370a4a117ae73c48f4d74ee797aff8752e4bfe9a199e250f959059a7f3c9a39fb071ce431124e26d80d7989c3215731614610c7b452ca33d598ac20705cb0b795104295392c98cb382ab40643cea143c9445d463b9cc818e387d3b7c937edb634116c13f26b288e71cfecb5472c3ca2acf1301ec896f557aec7350210b526095cbe4269329c854b2094fe41508c3d9b4ca48e812f6050646cc89c882e286}
\pessHexLine{4522e55909773df6e8930eb229d18664b5e7859453efa928952c44085639d5aa1ccb52753a126422326de1e3a0286e8e65c1cd4f99021f453e4984f1c28b2ac85495fe26135359a463995cf2a2e5e39d5529878dc6419a27bc38e7a5ac8a9097736bc774ed581461b5c0f57910453c7a72cdc38a5c64f12547188950787df9e9cda410ed027df1192f329e8c555185aa2ab8e65286f011b191b8f875ce8b00cc}
\pessHexLine{51764aae7c99d3c234b83ee7e1173c5731dbddeff717ee3de541a1263c50251bc0ddfe3c412232c50baf543709f7e2e0929f7cc5d5099b820f792750aa10934a71f62a91e001268a824755282609c4a4d6eb2b1944bc68d4f042631b7df71b5ec8733e4d74dcd6373b8cad31b697c741c97f1528b05795d55cc61ca3dae253345f9f5c425c96ebe8c0e070792454d9e95c0685084070f6db94cdd821bbfdc3df}
\pessHexLine{7ec75e9d91886cf6bad389f814823dafd41854e5cc493591cb0e8fd8673b4eda1db84433ab7871b38266b7bf0334c37e4bf45216dfcdd30c91cf81dba5cf5db7bb3fdcb1d8a55d075c84b7f6dcee6edfed82a1f6877bc3cf607b9bcc7db3db1df4f7e6966af9c94dcbdb1af3686363087aa4e8f3e6c032c7d23c7559d752c0b09e08751ce41bf852f6dbca18542213c016cee0c0e8ba873f77879f1e2c2b5afb}
\pessHexLine{45a815d6dceb6bbfbc19823df4d7ee60d0e940868154906a73f8218a1dc1ba2f059c0876fbc7bf6a0e4e3077ed1bc82f6c069763a4bd7df77bd1630376fba77fb2880917e406c9e353b83556c1444056b9810c3515706e26f2fa799b3e230692bd499111c6d98c58e005cd62542be0c4f875043bbd6317152fcb711873ac34cc416ad09016245cb11cb5358966fee4783924708119948d887cd9d54091074560}
\pessHexLine{9d16c8ebc0724482dd3b346edffd6bcd466fe124991d66e0cf01fc5b264a7950426683b4af0cad333b3c02b3e7280e71663f90503a20db1cb05eef3b852eb86072d3b9a74390f804896d5e701d532d8b277dbce590f7fd0964bca8d4ce07219dc90d14e5528098106a2e8b47ae376c57ead0a1c8a2b8d7e2b1e28abdcae5955f5661f8fa319329bf089a45052cd289f68bbaee36e16931214bea159724dfc29a}
\pessHexLine{5ad21908e4013042f28dfba2499051631a5f4e7da0e68566c57cf81b4f1afad157f202e9b19ed7a5a1ad3089bc18fa09471ef03fb15964307b1883596ba98731285a06a015ac2fc8525f4b0569083c1fb138ea6863c5a73d0841cd4a5d49e4f29a058a56b6860bd065bac4be14918a47c8cfc3e39c72a8dbedd9192d7909535944c7101d3c808a73823565c9c5000c31df39b7effec220e361ae23a9208ba526}
\pessHexLine{a8c238c82e202d6d4b7cedc2c76b75a49dab6c2a9368836236d57970752cf9742a4201f982b2816556cb668c4525e06a08c4de49af3d6fcbe108c854172f0f4356bb103ea64a5b7cb0df90a6a0d6211bf4df0ca0327d801fb0460df6ad0ca7590e8670d53806efb7be01c1438828729ddebdf1604d89f2a715c695af3f407e9fb4337bc01f1f9ce15ba90109d10be01f915d346ad69978025d01261629130a14}
\pessHexLine{c7c6782d48e348eeb7707faddec40fb2aeeba922800e00edd99e72718f2df3f8a6c42600177df0ced8d25ceba40c5f88251cce19c4bba3f120c405a6373b2328e08e4bf0f36e2b72c8fbbaaab193eef053e385bb8568816b1be94c923ee9eecf33d9c842218b5ada3acdef9c003eba071382e3e49679606ef2f68c39ed0e6efbc3bf84be14c19431bf463eab02f6a0dfff99beb378149d328673dab2ef0e5a15}
\pessHexLine{86283f49eab25dd76dc49d8a6b1ead06bc0405f15b8969db54b01a109c00183367803a1fb7fd0dad18fc4467a253d0aada28b027bf066cc16edf7faff7f5063df365d8db8843d608406a36dbd32fda5ce76a4b0067b3f35c22c0d35e03142d4c2ca6ca9b5580e3fd107dd8d0dfbeff770b9943dda722682e3f0ad40c17ce3007b39f6f65614366021c612c65a9cb2e3070daa089cf6a423c256732e369ae6e98}
\pessHexLine{732e2e6205f4a1a7734408717335166f39e526703562dc9a285e4187b6ac4500698d1025cfbea6de13fdbd461633206850069598d2bb82aec7349bbac6acd89476427b594d5b0389d7f0d5e1481ddd76bea6f75b627aaac17c3bc5f0f438a944ea4d0c874db776d0143d1dd23824eadcd9853f9603efeb3ea43f47eab5fb1ba2171a5592f5c051d173b01ed435c5db52a71b60b4d666cf3459af449e7a72b4c6}
\pessHexLine{d9250d46fc89493eb97dec5619013c1d9f6a686f00f518acfca28d31d3c82c8249de1aec45ad852915ab4d072ccc56ba72b21a6beabd7c4477fc718d04dbad17ebd46c772da203d177dbbacaa75679d8365632a29fdb5dd7d1f659d3d2b2f22d96e260e245810abc120d4cc06e21bc7cbab336c634afe4be8dc9fcbe7d628b272d6055091810a5c3342d273810a66a56f46205c700b789b1741b97acd11b830a}
\pessHexLine{62bf7117354166890947bda6155389f03bae468b0b712e18caaca4e9a74436fffd4fcd69b873175e5da0db2c6697ed0f775ed018ca9a176c9d2fea8534897bf16617bbaafede8e8951bb576912701ba0eb344a836be6dc4129288044ba35ec88540fd14046d75d964ea7f1c706b8005704b15698392b2e355fdd057f387381b5f09322b13b7431c5cfdde80e71487aa0b3bf2521c2150df896d81cf51bb4d7e0}
\pessHexLine{d3ce278f1eb12f2b7af4408f39b04c327dee4416265584a15dd2ecbfe4c656d0dc0afa824f1eaca958af838f61323dc6819e82c631bcd44f402652c5352862574265708fe97c0ab91a9f5ad4c8c93c69f149948f67de18870916d043bc6410f4ec21a0ca997fd6d5066b8957e6d356c44311714af07a96e9e199a062640e9ee334235d3dd1fd3b8e80f7769ce1c170b0079f1020c34334db21dedba1c762e5ac}
\pessHexLine{80be00426f46175d77c76907de3431b546746bd0432bda8f0c1fee0407b6618c4569d93324b794b6ea0286ae3d5d9e6c992e1f59e371b329841bc4d0c81ea561e8530338d718ccd1c767ae379847234b0f3cbdd26c8f625b9060354474564afc4cc7e1b4ca484476f40bd052eb8dbf4108d3ec533f0905308822bf200ff8cc77dd6dcb87776340265941680630bed58fe2b1334f2df151a4d1c753804320d941}
\pessHexLine{46de3e528340a0e36d412dddfa6de2db8b4f5fb7d30e846e73a36a7b8d505c6741eda7d547851d9963bb30f25ec7c4393f3cc26a4469a915dc94a13b0bf3d8ea09cc4491377a41665f9ac16fe0d5c4dceab345cc452fe6bd7583597a6c69462b382f7d902974a26bc780f7c9769621833c4f6e40226bbad2188abd42f1c3a0543ea4b55e242ef153cf5d2f008c5ce8e12a61001f6a968fa44c5789f610e3dcd9}
\pessHexLine{cef856bab70ef2bd8ff0920140f7871b72c77946a63103ad4595ca569da9c8e09813a02deaa36b8da2002f6732cbf88539edabefe97e4251f064b2487d800c68a6fe61ad14db031d9dc6fe7a1d7b666504aa4ac74950d234b37e29209622e49e2e56e755e687f896c0ba50359339ab918426322f24f48e08e8cdf33e5e330956161f53345023ac3f1e7ef3ad862fb9fff38f15ad05726d75cf7f8ad6da24f34b}
\pessHexLine{a1e2e3b562438636c383e6b1af75261a04e9e409be42d214dd1d8bc1229ea4be235f9cb8d3c4dc5c3663f4e6f22a15ed075d53714d5a6e71f16aefba1e3aad6e4e3ecc54dd41f34c9ca4b7f15663b4268cd10e61d368d7b46d17a3334e1b0257359e83f3964930cd6678e837f45b80a26d4acc82684be7e3b2669ba7c9ae1690dd948c7468749a22b8ce5c6428fd8ed8c248ac7e0a777773f83fbc11e6fbe61f}
\pessHexLine{ae32acb32e76877955c6da8a816a03e3f6cfff688da20fe807b50f7a4fdc41578ba58d9bcb09bebb06b6d25de8e7d48043e74f558cd19c01df7bb31e5241cbb7ea9d37ea2f9b17f1c2daa9cccc50890bec05bde6ca3e53bf29f711359affdf8e929eaae894e2d4f369106daf9d2c3fa81fbc5f4b66f0202ef9b0b385285fef6ccfd757177659a9bc5ac309be999746f83ce6d8d4bed5944f175b37db29d342a6}
\pessHexLine{3ad198c8334c4203c96c2758e3fdf9ae6b445dd7fabe13df7181bf06a181b5172657ed288a354fb9d0fcafeba1561c621be76eb839b4875a8d8db2874e685784c3544aec10d6195221a72f81262f448658f3f0086df641d1b328773d609b8747c6185b2ad0bc7c8bd8c8bc09b9335cff0ac29c7957bd88a05f3d4089366680de569c7c192415b5368bf004edc6019c50a4eac1a50e016b0bbc55a397a770f4fd}
\pessHexLine{629acccbdeacba7dff3daa8ac31f9c8ffa3debad98399065651f13acf4701544d9fe4af3ff00504b030414000000080000002100356bf12a920800000117000020000000486973746f726963616c2f4d6f64756c617244656e7365576f726b2e6c65616eb558cd6edcc811becf53546ea486a2add94dd691ed00f6ae166b405a2b1a013622c85cfef40c19916c0e9bd4cc68b1400e8bc0b9e59263b0971c9227}
\pessHexLine{c83d8fa227c957ddcd19ce48f2c801224316d95d555dbf5f55332b2a5937f45da61a59677198fb6fca464c45fd6d98d52761560eb23b14273269f3b0fe46944abc93f5d59bb783c193fd5fd1792a08eb53b12f16b1508a26619e47617c4513595361b8e8f4683cf6e94d43755b2a6ac023eb242bc37a39c8ccd114cb3ccf54264b5222ace394f0c4849126dbafc224110955b598640b8f6ad1404f23aa99cb01}
\pessHexLine{b49c8230a7225457caa3b04c284e457c6548d6c2b546522f6665d53666a155fe802d51d98da02aacc34234d0e987f2078ada642a1a1693a94e35965e0aa853ca86c4acc5b9103828db2202979cd04a9db9c8a669a37cda7f3228215555612c8c3bb63d3a909528a91789af25a2a0b286d5b6cbdf8930c9b352bcd64a75ab676d7926946c6b04804e65be2c659185b911a8e5bfceecc3ab7c0add9ab4380ee774}
\pessHexLine{9a5dcbe655acc3761a56a21e23eeb91887fc7f3d1894b28ca143db84510edf8898553152bfce43a53831064a3481acb49245b83813f137a26a527af6f4e9d3ad3d285f379108e14cdec57ed8347516b58da08b5c421865752d9236ce70de256d25a59fb0013df3907ffb346e8dfe703ac77402e2fd286bc8e68b92f9b5a83d9d8c212175b096cb39a214c9165134493630b9ebeb6c6e95e8a4f52911fd589613}
\pessHexLine{383fa1c62450554b39d1a1c59bac454129a21dcc39319d92667448b73fffcda58befc51f442d697649ce5c61f5187565b69c1cce3ca4b9f2f13085df6efff20f2add01e1c751056a09bbcee8c38ac0fd30a21734faf56ff6461fca3dec98fc7c9dc1ab25362d2bdcc8a77ffc132d6e3f7e9c2b6ff16286d3d2cc88db62d2a79a423b32550c012a4b5af1cee42f39b3c397103057ae4b87e688d1e1edcf7f779f}
\pessHexLine{7ca199950d83d30bda5b5b043e7b85d81f60a7c397142d212147fedef0dba98e94ce4edf460d4e9a8144465ce474fbcb3f65293c94f9ed2fff628ead6260015939b5cc411d22e1943d8fd8bfc68f81513bcdfca60e3942fd832d5005261102a43beb0098495cf6681a5e0b4a55ef70cdc656a2f87c6b7d2027419608e47109d39c3e255301fb82ce4f4c00a318bb587e5b4e649ed043ce03453da70b8b18afa1}
\pessHexLine{7e9ca280fdaa55a92d30b5121dd87ff524bf04e37ffe4d6211c60dd4376f005ce4624be58d76c8dac9f0b1986dba78d34a5d07acf93dcc0b6fe99562e65d89e5fd513a6160f605102511c11a8f21cc3fc0ef08800a28d5528dbe101a7830c2db48905afe113864a2e398baf2819284e464a317b484a01919350683aaceae43e04b2226a4e2b0fc169201053f9ea10ece9795d8fb892e80b3c55814598d24a233}
\pessHexLine{d4684111b6cf3857a18f530c0fdc3dc7fef972cff96aaf1846c38367eef0199e0ebe7287c5f00bf7ce51470be4d9ce93ee9c73f014427f0bd1fafdc3687830da949d874b89bef548c1f4e5d34ed286148840818b1d62ca9e7e5cb0054b04941fa3aa4aac8df69c9e570b2a866bcb0b7768552d0c549f9b5e4ddc5320ac07d6e803a2a80033602611a2c3d6e8aa592d2ccc8a3c2bccb4c0e20d4ca3eb265cea31}
\pessHexLine{cd314beca32be9c22fc1aa447d6d9e6309f457e8e159ce10d11b280695410d0fde404aea4de8a6da4871b78f965408eee62acd2a1d4e3b545c87799640b81586c3dabcd13d80bd2ab4e57decdf06fc952b77601f3c6b0b689c62143b5a88b865931845b8065d7fd4b9f7c6b686c1aa0d6935026bfc27b4318828b1f4d674e93b98758a106d22654f4db7eb495d4fd8a1f48372d8182d00da3877274da6b5078e}
\pessHexLine{86f7edeb105ac8962072754f32c1b07d40fbfdfbb0f1712ce03d307f260ddd27af9f425628da878e70b59a3f8c4f2fde5f7220bb727a3fdc39b57455d805cbb20602a9652ace240a02d309757dbd59beec56ca551b5518d9d049f2255dd84d6f5d91deaa1a3d932b9ea95d8fc5b10bcc43d1e6e6a19273cf2030bfbd378bdc7bcdc304febbbc6b80c9363325ed4cb6540f343b120ad1eb40a6638b3ec9a6dac2}
\pessHexLine{e7d9bdcf6873b29f05d85e79706f730afa9cb984494eb69090d7c6bcb62976353b9839ef666da01690e62b8288e999a2678ba1893a1a44138389d3ae53a40551bba7cfe5dc465e23963c86a02506358f6ee8890ec02cd1797231be7c4ee64e719d35cbd564730e51fdc2e532f03977ce856accb0a287bc35d49fd0893956fb8c28ac2aa4a073af9000007d65304b4f5e9a21e9256e2f61ef0830173ebb3bbed4}
\pessHexLine{bc530ce2d3ba53fe08caafbbce4d7f905e2f5b6d1d95caf923a83bb3ec5cb6da796ecf76bb19d284245879f218ca6cc13244db950d251ea6e2e6630f364b3b4f7dc7c5b1ab5d681b9dcd18f6daf589abb533e576bfacad38726259d436139bb389af48ab234b1a88d97a17296a4654d4edb228d88a380dcba9f85f9a9eb16a730ed936ace36113ed28ddd3c5e3672e1bdc6865cc1966acd932c6e9c86c91e9e6}
\pessHexLine{11d03b978ecd78f3ca5c140113a2d3bbbb47421c7f23d8be9c769f4a3c9ae34a4e00808162bba9e1b2f330a9c779ab47934862bf2ded883f8103bb9169357a5469888beba7468fedbb263cd7c1eb044a1dd2ec45ffa2f9c025d230e8ae864d0d8f546edcfbee6b7bb6816d81aedb357dcbfdfb362c9bb6e0c1036ebac3edf6ae159b07ade1fed4b861e735d4a9fe0fba7dfec536cdbd34dabc308df9b6bafa9e}
\pessHexLine{d3dd6a93ac8020bee8f56fb61c3744e9e12ed37528d36cd675db018cd97f4eb210d3d0b5da9f42c623fdb8e5a4cf0cffe738579fb4021c6d2e6a9abfe01dc28a8abf6739f7dd5a3be84092e349d2cbdfd12346c803975edaa3f867871b7a8db0d7351e64baf71ebfe236ad5403feab7a8aabdc238c7357dc06bb602ae69e4f181ac0afad31b7e36558bcfdf35f8d532f3781dd14d98d49b03472f9cadde82f2a}
\pessHexLine{b6f19ffa80f01a10eef4e72d0cf6b8bb850b0bbaeb925b0fa0fde9d7eba1f243386ca71aa73f74da2074caf1a82eca847f1ff8d2fa5f504b0304140000000800000021001e9d15542d080000d615000022000000486973746f726963616c2f4d6f64756c617244656e7365576f726b494f2e6c65616eb5584f6fdbca11bfeb534c0f05288be68b94a040ddba40e2d7e019ef8f8d24400e812bacc895b430c995}
\pessHexLine{769792e8f6dd8a223db640d1632e05fafa39fa4dfc493a33bba44845b6f30e3d38147787b3f3e7b7bf99892a56da38f84659a78d4a459e5c964e2ea4792d94b9326aa14a910fd443526faaf28db4ba32a9b4efa4291e97be1065a632e1e41b99ea8d34f560f0d5e92fe0ca64f89da961e61f2b91e1c202501ab6ca95d25a99415586f5042eb475165499e65526c11981ba2cee0cdc5282485d2572705b0d56e6}
\pessHexLine{3275323b5565267790a341360623d92e3ca010f696f4803699347c9e91e952a6b741993250e8acca85015b153681d3af06a528a45d8954c2f5efdfbe4dbef7fb5fcbd2caf7dadc5e5e0df44a9670ad36dabd4c312e16aed17099b1081c095cb3f68d1459ae4a796d54212838999c373189d67006f77ffec7d03fe0fe2f7f87efd01f7ef9ef3fe93100f8133c83f3df41f4e1261e0ff9dd8ec6b8823f0172e9c0}
\pessHexLine{c1d979ab7272b21e82e5bd687d76e69271ec92c9e8f970305819b5c13c01c6401b59844fa676255332c5b6c6f8af8346dc1826e373fff65eaac512d344d2f71fffdd179a9c3f3f21d3c89a1a756082aad4295da2f04296d2885cdd518ad6848025bb72278d26ef2ce20b3e786d71efac1bef7295a6a8462d1bc7f5cc094cf2fda79f36228fb798a4fb4fffa1a3518483c052ac5697797d5c77dc7c1b3b53c929}
\pessHexLine{62e5c62b2fe442108e4fe1e50a139f41a6ab598ea063e45416b6211062ee1064a9ae4ad7a03bd5ab9a7e136e5746ced52e19bcc3df56dd49dc2c5695131c15276e1127c2211c31e7ba94981107d6c915ac08b97c325e127f16e394c0833706a22d65abc1cab087a40304614c061e270585676b935c960b0e3f2dce3ae05943919095b885078c463304cfe4a418f9557c9d8c2688a3063f684800cfc3d6782891}
\pessHexLine{c928b32620adf8def0ab87d07e7372ffd77fbd38893a12c360ece8798baa0713df85f37aef67e351070a7840ec0fd90380ac0f5f4c7de4fb5099fabd1e50024c4a5d86b42244909f18f39e302e72612db1a57fb5880df4ec955a5c6186053296f51b875c4aa4e3f1f786890d1990890d4300b9d6446550ad408a74099e07312404b823ec980c2e11a8de7c50364010cd40b31172724eea19acd284cfac140629}
\pessHexLine{d3b698e3b3ff58f8b4fe0811e5fbb542ea7310e1138a2121ef7b923a445d6e293936719a421c162f682d3f80a2a1c5795582224630a2bcbda4df39b159c4f9d1f3d72544ad48265385b5228a0c2884d66f2f86c338bafff8375071b348881d8e2627173de4923b534c7d259f74ca0398fd671e7ccc0e75fff1a3a58f0254ab72aef38c4fc3374415822fd5e5c2bc340b6815e1166a923b07aa0fd3c887c0233a}
\pessHexLine{49f0748f5295edaee6d3dc05484ed57c1e7bbb934216531fe89b036f09e43fd3d909e07d84e2242ab07c8c880826ad6b4b2ccf90a28e26b12195f845e185d8130115d5f07052920a93a1d5d3aa541b2e52ac66491f0409acc824800f34f1ec3cac92fcb009f8b429013f0897e02d26797a18baa794f74ed4546b1fba936053515a888e7e97c218233019f653d0b10a13675ddc7584aca20557afa45f99ab322e}
\pessHexLine{6d51e553b99ee2e386d89de09d2e45b94084ecc1d9a0bb635f80ea4144473e0dd3bd9669372fcd0972873dd20321e9af62bc7985ccc415ff983b98404a11f0b4f30e3bad401936c5a8c590a149d89d71e716335f703756cd0842d44871f1a335ecc55456217b70d95b69ab9cc234cfd067a42b4e02f592969588dc6087549f728786a4e40fa506ce6916406d558e4d0e05b9a123bcba4c938f549e680775a024}
\pessHexLine{a2a6ab1597dc287476afd896efc43679ef7b51ac17c3cfa84b304bb14197765f5160d7ad9d47f6ebb02f695faeb1737da5d0dd5dbb81f78b38b12abe9535d5b946a13b586fe4536a10bac57b24102e548f25fed95bfcc7d13fbf0ef2ba627135a7bb0502698bca1697db59f745e2cb5ce4d6bfa19ef12fd7e78e1f14fbd2f75058e610b99f7edac551e36c20cf4e4886095e9a6532c6621ca36cfd886c1d6427}
\pessHexLine{2ced1b3549466021e5de03cd8fc9e50e6337190fcabe34ef9ed05ab870d3b12303c6e79f218111e84522eff32eae3f67f356d9030a7498afdeeabce246a04728fda0c42d38c2bbaf24c41e9c16a2f669a95dec21e1856e8e4485d9fd0b83122d73fcbddb13769b99c70246bdd9af4ef6001cbfe8d782de5df1f6f42f0c4bcd1e936a75f5ef8d17dbedb7edfe92342af627b8239bf465d64942e3decd6fba9dfe}
\pessHexLine{d738bfd2c488fd10130f127e6a240601e1883d938cc370daf6f61a5bbb99ca95ab41cf612e545e993d4765aceec9deb821a6d001f23c897364728da33a1c6b85873426f2a7f073588da728ba603c4bd28f769a24acdf7507ca1dc590bb80bb64dcaed69dd549bbba61e15d324e689ce98d174180bfab1f16d8d27e1f71a874537b286eb1ebd921b5d5f8f7a283bf2dbd7708c287fb697ad09d62f0e5316f6f46}
\pessHexLine{c82a5ba99146e01c1e219290a648278558f9fea5a2f8371cc107f623c2f24f35995582cd4a0c4f8b614731ec50582a2c4e9c7a3f7e378030f37c8f85aa1dc8fd75f13ec73e6ae4c994c4e23e25c7fb9e3aeebad7612bace4d26cfcecfbffcb50679c1c1da6cbb7522f9e9d444787ccf1f00f071d2eb7a6513be806bddd79fa98a2f66b6ab7dbf4765a63b3850f76a9b7509c7710dd9b58616e348fd8a83c34fa}
\pessHexLine{7c46cb59fba6b2e3b1f70f3bf5e76de7f940ca395847348cc634843fa3e692c2c162654e9370a3a0c508efb1a32d6178caad026bf05e7db837e91dcd844278e60ad31f36d085dd31e1c903c2f5fed44d9754da428095bd73e021230df7bb9323bb83eee50ca317896076683a3bfcff260fbd9baefdd3c7423b9065467f0ffe0fe4ff00504b030414000000080000002100f7269fc253080000941400001e0000}
\pessHexLine{00486973746f726963616c2f4d6f64756c61724c6f77576f726b2e6c65616e9558dd6ee3c615bed7539cde91129759a90b24ebc605b2c9269b60b7716d170d606889113992a6e69f87a46cb929d08ba2d8f6b240d1cb004581b64fd0fbf64dfc24fdcefc5094d6bb1b43b049ce9c39ffe73b8754455de9965ea8a6adb44a451e7f5db67225f59742e9574295a3d1478f7e42dfea4c95426fa9d6b2165ab4aa2a}
\pessHexLine{6959696ad7920a299a4ecb8c8a2aeb72a149e822a673ec34a29054af45234769b591ba21414ba172d0366bc87da4656e79b5b269499419089a2e4d65d3d0424280c4e296f9d4b92a57313dfa68548269538b54d2c9f3b3b3f89515fab2bafe75a52f47552d4b7236bc9022c331f9accb56b23d5c3d5f6b092df28c06267f5ec1218d629df658bd723632cd37952a5b23fc4457d532fe42a54ccfee39519baafd}
\pessHexLine{cceaffcb4e946d57fcaa54b0a338ab7238804eaa7c5b568512393bf6113deb1414602f665b91a994561dce4a58bfa5acea166c3555a5a4ca47e01a775483558e98912c5bbd356ec9e4b23f7c44777ff82bddfdf12ffdf52513f3c3fffec69711d1f7f438a2848e7f4ec1c53c9a866629adbab29d4c23da88bc93d8c42a510ee7b5081b1d1df7220c2505b3b1a10c0d5d60ee8f8e98369e46e6329b3c09472318}
\pessHexLine{885816fe74d2d432a5c0f2b0a28cca211d5946fb52ac88784ac714b021b116e54adacd302e444dc1b22b49b13186763c7bad42ba7bf34fc3ed5dfc66e0f764ec4c66db165bd0ab32eb4c3c1df14a96528b5cdd7224acaed7aa5d1b77dd4a5db1d04615355d382173b3c559ec38a8b57764b5804f4abafbe15f9b28bdfbe1df2c14bbfb5ed4d774b1b332614689bc4a60e6dcec1b6155996f7b8911b845e60888}
\pessHexLine{92b42a9bdd13fea2baba4e58d5a8e8f204c91439b71822268f55f99be75751ab3b99a008ad1cdec04a0a6030cffffd0f89ba86d8a1a4954e72b96c1d43d4051ca22871cfe9da04ca99c75181cbed7d8087f12c74841acef542aa42aec441ca24e65043c1659f28bba006979359485324c8b1593a4bd7129820e1d7d797611fd841903c4514ec2764cf683e1ad55a6d448bba445d49a1f3ede7154a28c84943b6}
\pessHexLine{2fa790822baf5170eb37ced4aa0c5d111e1d8f6c01dd6c59935c2ddbe7cc0d6c02200ddd4654ca15ddb22766e3db3897e5aa5d4f6663ed6f9f4c82a52a55b326967d054648dd9d7ede4f46c764818ccb1ea265002958f1828f7377e34b7167ba957e4b777ffa073d1d079e70e2150d27d34f7a67bfd7e2dee0b5d8487ac1543563ef5aa69709f0ed125a4d263a84b8c0c1fb331443ba7e29aee342ea953c0139}
\pessHexLine{3b6234c8b1fb7de71120e825fc68e670f3e4661b4ff173ecf034db3d2157d817c968af266fb6516f322aaf616b6d39da63a62287cf282a5966119ee624d08ae9eecf7f074b5706dc244c2b95b9e452242ddb4e978de919a6bf3688236deca6b0eba69b760dda2cda8823ac73a9e3d167b4562dbcbdb5842907b65a722b2f18df1655bba64234974d6402c76ba02b4c6b4ed97b7ea5ef39c38920d8f469f6ee0c}
\pessHexLine{3ca88b530ebfebb2a768815dc37d3cd600749f628ef27c4079c6e3832134b6e6741a4f1dd957c336152cf20a21dfd07df9cac58e43a7e804133a37ffbf32ff83734459e6aaa0c7141c54401882e0c9c8d8ceb2bf14c6f3bf851d74beade5f877748129a23893856258a3d3b9f5cb69688d0e369369380e9e8c838fc79b0963ffe4a75c3be1e413dc4e3f0e2758b0fc79665a635c7900f7814a1bb664fa184c9f}
\pessHexLine{861396b781c5903d099eb2200884196555a69879ba562c720b76753fa2d8505d7c37678ff6ba7c07b6f74c45cf6f64da7116c45cc1c339e710a90619e3f1ea47e48d1d0c96aae5f1e6ead3d96b5bc63d5c3920db5b45796edc41eed98a09f2ddde6cbc3093e13366ba010b1e6221edcdefe9e6eecd1be614dd7c7ae5a17098e91b07870c00bd673634a6d9eb21cf1e0f0dd2bd1a88efd39075b4640645848391}
\pessHexLine{b711628e8ae6886371009d437b3c1f0b1d8ea61659c6666176f2b553883c3f954dd5690caab125483255c8b2816dacf695074976aaf1395cc36dc7316dba22974638ee8c138213c3e60bf0908e650fb4a1a1dad948176f13cf3deb858930b4fd8568e346dd4a0c18095fadd0306e81d68d33cb1f6adf090db69f70b86c06f427b0f7cc24dfd1ce3187a012680348bd8fb925186bf7aaec9d41273730b55667b3}
\pessHexLine{d2954b7ee5d83130ab2b334a79dd0ce2b05e0f51ec7d80655bf666d8a0d138050324b783877960eae75f1e734b7e37c1042c6f600c71c878d044c8dc0c884118d988a9c14dc076bcbd3f5266c6333d104a396acb37180e3789fb050b91a36fcbec9c0fa795d6e88149d5b50033e6004d7db204be28faa183e7c8f7b406e33113c8007d913390a75c8a63cff1956b36f206cf365f3f80b4be72f08ecd95e30eb2}
\pessHexLine{1c7b3b7e67125958b0c5cf1ee6291e1ad9cbb2d7c1140cc2c17b98f861f41eb8cd8c173299aa4c86bd1fdaaa15e6bd8e0fa3a4f8302e83f2300a833c1bcc380324e4ba1d8474bf83db9046f7eff1ec71308023aca8b0f96eaa4b2cb60ccb6df2014787078e74fae14dff9a1ec2e7788fd8f9983d6811cc2ecc7f66f32af2ee435006ea3f0c5826c3a448b80e4c740e7cef040fb707a3a2297b1ed63437a45587}
\pessHexLine{284105c9f8bd941a27f8030b120939287dc38ef0de96e65de646bb5175cfc79e98be86335d71e5e29a54b3ffed27afae1fc91bf3e103dbf643cddba3057f0a1a747b347a4465c3ef057e5c882572e61e50756ddc39d47d5b39edca18fde2e4f07438789be737d22bb893b1d074326e694d9d03f71a6e84dcd95c31c386411ff15fc0e2dce878f5210e16eb0350c708bfe6f0df333120d2fcd1ebc617e0dabcfd}
\pessHexLine{bc3511f9f9a297171881167d185e3d2e69b55a1b600a9d1a9cec3b7746ec10aee8c30cb58d86a17f30d8f9792ff451381e0e37fb8844177e2bda558a4703c937bb9eb00316a7ef1aed618499e6de4f78ff07504b0304140000000800000021005c92cc682c060000101000001d000000486973746f726963616c2f4d6f64756c61724e61746976652e6c65616ec5575d8fdb44147dcfafb8bcd9bb5977932e55}
\pessHexLine{b5b02076bba888b20d4da54aad9668624fe2d1da33f678bc498a9078a8507904a98fa83c540224de79ef4fc92fe1ccd8cec736e95655116d65a733f7f3dc7bcf8c459a296de8ae288cd2226449f08d8aca84e996d8b673a20ad36addd8fb88ee4b4ed81b0bc9923d21b3d2109751a6843434529ad24a817aa7fd3e094926e6c474188b4b1e916406ef169ff2b03442494a7834e63aa087908a78116a91c1330d}
\pessHexLine{5529230af13405691e2a1d15a44695b1d0942ca194e90bae5b995663cd5262908f142f482a43c2143c19413fcd44020d326c88b7cab866ce2d8255c4139e7269989ed198195e04b477a32559ca8b8c85dc2510f418741a745a3020a908f18ae8588cef3b7b4a17d5c609d37a76a234a7afb9963cb9a3520600fa702e1261663dad46369c138485248ed5b49f619dee7059f06348ba1f5f2463c06be2f41e9bd0}
\pessHexLine{ddd9508be8b481abf2e3627aa859c4d568e4c28465350ab6576d8f1ec1628dc2b004e48694e46de2971cd9874a869a1b4e1361242f8abd0a5b6ab00d59664a0d6c9969a530893268ce09b123ffa4ae0f5e23aeb90c79e1ec4a9ac478203f3e0d9312c575d5cb34bf14aa2c2816c6018e454096d6f51cd4bea241c207959bef53cae990e6cf5efc404fcef863ae15e5e7e44558fc12a8a534ffe957bbed933759}
\pessHexLine{5b7b0c1828f75b843f5e6ce5e7cf7f24d1a60ecd7f7e451109a8c43dac77e853f4dcb4a732c0e63a24c2165ac32275d81822af4e054bf73327e6dc1e3a0f0944433a3ca23056aa403b135c76c81bced0d9a188b84f716f21895a58d93337107547d87205d02eb87ce84a15d164ab11af567a04ec7b000c75373c085554a9858190119fe29da8495f3ce5ce639d519d86efc48306f207f59c596c6edae0863378}
\pessHexLine{8a0a9002ba25b1ffd1137ab2c9ef035ea852a3f4cee2a09ed8f3d607c93566979ce233800e4341c40c0b0a9b908db373ade18193bdcefa3d6bc7ce6e93c962e680dfb86bbb518dec3353134cc67a20fbceaac5895159083946b4b6ebc298c931bf22bc63fb6a65c1d9a75deafa78548d79b346ba88d584de143eda476548a57cccce3fa9ded590f72d6bda01766c589461687fab8a831bce469c6309fe9a7031}
\pessHexLine{8e0d667585531d41b4ac72cd00680d48d8854c2533a95201d2370214b957e425d37c0fcc636a5aa789d2178d3b4b2cad02644a0bb2af58de9d0fa50d8bc33ce64414a063d78fd11a2134010fea1365507bf164c307fe1a1fb07af665cd07afec706758cc31dcddefe4ea9ca6b6dca0a29198dee3720c6ecc177bb1dbf4aadd813b890af2d06341a60adb05920f9e5aa75ee53c4022b98f6ecafca0b3b0125923}
\pessHexLine{a352d2604149479f5177b1bf89a91a156145918fe7f174c8a3afdc20c7a96ff9ea708dd55cbc9b886de91da6162dbfd0c954e6067c9df296261b4e6ce4666e6ba52bedc611504d69a4558ac350e2186d66e7d861160cdd222666e1213dafedf0293a8e12530f957d1af29ce52a85bcb27b2deab53d7acf7a75572a76baa4927eca9204e7f392040abbb28d452c1affcb1160ab3e9db5e9f5dfe481ee05e6ddb6}
\pessHexLine{ef741658147fa7f5b52ebae48f0630e8fe8236993f7f7e45aad3b6ad27968de6a3d0db84bb6f0aa39d1b1fa7812a0d2e8841c5352830c80a6ad6e2bebf88c6eb1ece9ffde6dfb8e92adfd056a36cc53612ff42dda2b07eb0b5ffebd37119fc69001717aee331af420aebf2c2120cd9a4760f76bceead6ee7006f2fddb599bef05dba3b0f382e6a458eebb6d7ddf172b7e8fb3b5ea27083ab8cf8ab7efaf6565a}
\pessHexLine{3b1a0a73c232089077b0bf03c31d7fb7736b05d26f4b264d999e9529c78dd05e35c398834679e02e6db6a78fab7be0c61eada3af0b6953feb87bd0bd7ddb9e5eeb6960659948bef9d6b09d71dfce94d5d19cefd753f2d67986b81a1a7bdf9ebffc334edb71de6bc7bd7cfef2afa5e3861cacc9386b1c388ebb4a8535b941f55da96d11ef96fb64058d6350a8e1e07e570e44b42849de6bbd0fdd7fa8a3a6424a}
\pessHexLine{0b7c9b41f3ead14cf6486615a6cbcae373a152b1d719e08f3aa1366e052c53bdbb2bbfecefad5f01350fc6bdf6e703fb6fa984bfa8327cbcfea7b97179ef48e3035b2defeac5df5f19e941ab39f6568bd6dc48dc85a7b666db08550a12db027945d11f2ea295e11f5c1354f5f5ba29aa560b5fea1bbe6bff05504b030414000000080000002100b0e8e6bf6b0800009718000024000000486973746f72696361}
\pessHexLine{6c2f4d6f64756c61724f726967696e616c4d61736b732e6c65616ecd584b8fdcc611bef357944e22138a96745cef3a9113093120db8bac4f5e8c8926d9336c8b6ccef0310f3b0112233036b7248091a3733090e477e49fec2fc957dd6c3e665f521203c102b36477bdbaeaabea2aaa725dd52dfd4a356d55ab5414d1b9c83299fd52ea46bed4699529bdf2d40daa8fabac2b447d5ecba5da7bde7b4f1ed167b5}
\pessHexLine{d08da16b7349edae7a926025cda9a98aadac1f3754809f4ad1bc692811e91b6a2b82b895d2a2a046adb4cc3ca5d75d4b4a672a954d449f41522a74a5592969d176b5281a12b5a45a8a8c9675551a75a56865ad44a1be9219adad554a931557d599ac237ab9e920c42e6d45d149086a2953cba5aca56e695d35aa55956e20bb14e0ce60afd2691bd193f73c2d4ad9ac452ae9fce5c58573c0a7bdfd1ff3a9bc6a}
\pessHexLine{2d353529fe65f4a15a7dba96b580c7fa8d7381f79e8fced5b66a5fa4386563049ed755b58c3ed2ad5cc9daf332b9a41dec6ee86b4d2774fd87ef7e4bfec63e05e40b3cbd82859aaebffd0bd67e08b0f09add8b7d3a39f3c8bc45d5f295267fd9c1133d876f9df35aea559bd326a0b30fdcdaaf41b6b94920822813adb854119cb67814b5d527a20d3cefe7970d70b160f757709835372e2cdf5b5b0d4b897c7b}
\pessHexLine{d40debb202cee656e048f6407637e673799ed35ccbac4b65165b1ed6bd19b4dfa2d3cf79fbe9e9861fd778dc9c3eff42df6d0b5dfff107e6bffa3b564fe9f917b79160f3f60df03effc986098c78c2d3ef68777d7535d086bb5373c0e4000af62955ba38d0e5d4a10b6c5549cba8bcfefe1f7919e64515e6b9bafefe9fcc6a4f1e2755a72113e7cbd760e0452de70ce1cf62f06053e9b6ae6847f96e265a85f5}
\pessHexLine{b2e8a51a8f97b234ee8e6097a1cdc556523ed15acb14961aad250952a0c9c66320c572d650ca95f0bc75adb648551a43c7bc712a00dd69dc2e3f919f4bd8b759dc11c2128b471831610a6c10ef82fb1065ff3f00bd03f2097d8e3436c9c3d6f9b24c64f691cee49e3da0a6042eacc669c94da7f9f69c116a0f93dfe1c064e6f6b4d2abfa55371c2edeca145506997672d6cb088c907a4797d7dffe89f2907f51}
\pessHexLine{5bec3110ce182555cb1525d1b3450f3a2ee24fc8d5332881797842ac7487f3d50d35b2802294b60446f5e7186bba29925cb6143be242229e258d55c004acec63447ea2da060b5c36031baa061cbe0973600b986f17a34eab6db454050a3c4d2b59c9a58be5b820055129d647d1086e879c6edaba4b8d89cec099453eb20e2fbce60a52e9a0734761bd69ce9915e912bb4bd85378827adc87ed28285ee1ec86b8}
\pessHexLine{6b70ddd2331089f51ab137a17e51af465a6c41abdcb726c2722f700ab0bf2c64f92866141939c604fcaae6753bd649179958e92f11490540dd17a33d1d9c436ccee47bbcef270ef173a638cc56b030200002f7c891e9fb81c3bd3f3bcc33439a02d8071c519c5878144f534c6c2ee0a463a29746aef33d941e8667a7a9e743419b2883276374005cdd60843264931aec4c4211b4100c272b8ccc104092b1d0d9}
\pessHexLine{821315ab4602ea19ba8bfcfa9bdfcfac3a7dff8371eb1b76dd6c8bf5c6a2281823a2488defee43db20d8d4197f0a6cf86a1f44cda12cfb5b87e207841d66c26e02cfb030eed8efc154aa89e554f981f2c3cdbc73e523b6d2caa12dd835831db6c0f362325ffcb0aa0a97804ed04557923fdab76b82e96bd27079bebefa33a990d412ef382f6c61423cc9a291f474c006200acbd1fc41df4eb50cb2dfd0577c03}
\pessHexLine{9dd9b8d0e544edc26c375d9a825ce5a0318671bd1d939ab7c3a3d7898c50e58ca5a8e92c900cc1624cd6d15dae24ff97f723d2dadd8efbb1d0cd73faf81aec2fcb99c7c71e87f6b3abd0f81abf57f30210b285ea963b91dde5285d5ab13790ffd3579b77ecf2021297ccfe2334b4aeaae0a8ac610ed6186afb8c99a55d7f88e3c433a50012388f73a157f2c883234897331f9ec5bd405087b029e2b608b83078}
\pessHexLine{b317c2c42f264509dddad0cc298a5d0779b90ca7ad95308dc9c2def117dc256a1e3c007751239d6b511ffa098c45f108d22069745a743cff51c9434bc7f4d2cc645e2d318931351a4cd5b2d770e9b013b81ba896c3e434ce77fd48c79ee179cdadf7035faf2034b947baa2b4108a273b314c9356074f7e10fe6505334dc731a48bb13ec6acd999347ea7641987008b7791f40942fffaeb9028589accc6913bc1}
\pessHexLine{85d3384d0cfc242e7b0a9b075ca1e76dfa71efb70ea26786639a3e022d1a6ee4bf1d2f3e9f4c14feed99c7acc7c977779eb2cc3b53f55dcf30195544982761ae6598cb7eacc87b94cfe61b332700a6c96c6ee19c4b30e723eb2002b7fdcd0e0666c5f833bc4c1b0c134edffede2ca4c232c1b47bb79331edd81f9cf313bd9b3ed544df290c24e8997f819c5bf4cd1cb2c564dd0bb4caa863906f3e472077fa84}
\pessHexLine{331db402b4b3ac4652dafe9a212afaaa7c1bce996904bb41753ffe33a087917b8afc01e54eeeff06ec11bacfff33c0b349ef06fa630e3b811cd7144b063fc265b98dea2bcc5d5ca0faaa693ee5e0dead4ad5c890ec94250c5e4ca16bec25831e8fb9546da602d97aa8e7684a345d3e0df1486281322bde307c366766e1a7cf9801de0408e8a0640177a2f5e70f5a923f6ba9f63083496fcf3d38f9ce153ec1b7}
\pessHexLine{09e4f3978d011ab7c1a21f02de121a7e2f3798f79a4e83b9a647bf336e8360c2f45670127c13a6a9997b0ce78f06aaded28790341ce8e1ba798fed93ea39ad9bc770e479ffed9d7c625c3ca077f675085a5cd134f86cab16c03a712e990b1d9d61b5dbc3ba6a6b7a1b6e4fb8bf096723ee62f80e92a1213a9afa07e4f11c37bab8099d4b4f07a01ecd73f9e33b38788eb5fdff242c9306aa90aef12e279f448c}
\pessHexLine{2363f61c8788470010521c0c1dbe718ebdaf1ebfdf7fd71ac6581ea6fdfb903485fcf82969c03d00e6e0e8df03b407a58c3e9ade51d39e32e4ef41e6e5e685d51f673b9b04dd05c7a77ce0ee33cd2b7aba586ed8b305628c98c78153b1f53ca9b37b3ea4ff1b504b030414000000080000002100995047a97e0700004c14000022000000486973746f726963616c2f4d6f64756c61724f726967696e616c5275}
\pessHexLine{6e2e6c65616ec558416fdcc615beefaf78bd91d68af26e52a095a30676ebc2072516ac14051228c42c39bb9c983ba46648ad1c23400f46a11c5b20e8a9480f06da02b9f7eefe13fd927e6f66c8e56a5796d216ad0d5bdae1cc7bf3bef7bdef3dae5ad69569e899b24d655426cae4932a6f4b619e18a1b3e285b46dd98cd46dbb9e1bb5505a949f08fbd28e4607fb3fa193d616d4149244d6b4a2a4ac5ace9496}
\pessHexLine{39cd95568d2479594ba3965237d454d4ac2ab2edcccac65235e773a32ad8a4cae4d2e0a0d275db24f4196cd6edac5419956285d5ac6c736949e1e85ca8b23592aab6813f99d0fec1488ba5b4b5c8249d3c3d3dbd79e317ad1e55b5d46433fcc8e9895a3cc7c50402b4fec1afa4b6f2890abf3c2e17b858532c8fe17b57f47422f25ce66e336d8088130ccd3ebda85a9d2bbd70f0348591b6a8ca9c2aed6228ab}
\pessHexLine{85701e10a005c692433452581723cd5e5129adc539a147021167b8aac36c5525f4b82c71a890700b948441ec8d34960440012200903360aaa5f39d15954584b5917375e9c0cae59c666595bd3c555f4b8a967448d76fbe8be9f088261f7ef0f307cb83e9c3870fdd362372d55a8a8ae19ec983e2601236ac23dbb033fd328a263f7bb0dc9b7e181f4c7f1a8f46b55117a261286465e4d25f202d37fc0f6eb5a4}
\pessHexLine{eb6fdfe27fd80218ad9eb38bfef12342e21762cba8bfaeb3babe711744e14c169b26fdb3cede48cc66465e5097ec13a10c457a10d8af1552de50849fa463fae79f6eac8c46bad23e0962867b589935aad2ebf819b42538044e52b4b2307d8c4af3f6a3f3ced3179fcacfa5a9e8fc0c4e47043634e1e63d422b9b94522f9a223c2ef931161bf15252b768c2626eaaba5fcc79710eff0aeef8da51b13789e9e817}
\pessHexLine{1d522ab9102536ef9087c4e05c09bbe71475b8c6b8dae043b4e6447fc718d68822e06ea12ff44539e6a8c3c394af3cfe5434c952e9549e237f7300da33646d655c8cfb149fc5947756dd4f420d35c04c854f85b890f4154274e16c24df677bb0ed18db3c3fa2da953645e5de9e89e93c0ebefdc970867c18952e5f712cc647c361a4a2869ee429033ef6a6526fe0ac3f2b2f51cf83f8d238690031ca8c312861}
\pessHexLine{23cf5330b06828c5c3d196c7fc1ee87d156c1ec79d63ef765d220e961d9519d899669531922f7a0f96fa4440c0db0cd8e1f1d5efc4f5d5d5ca8ec547e738629702a27548e71f4dbf5ca7930efdb9e9e1f59b3fc7071fb804d836cb58fba2ae4ae01e26aeaffe1ae2806d6ac7f4ee87ae799c5665cb45e676321357d4e2c0efff78c346b2920ed4c822ffd872f4b04feaffa7be1cf54ad82026db11e37c443ba9}
\pessHexLine{4449d2edcf44fd63c86a5660a8d945c51f4f43e7ffa2a46823309658346e7fa1ed1b39bc3cd7b66fe72c2ad515294c6c97e880f877d35ea91004608a8771ae799ff6c85783e600d7e5f6fdfe7b6ad5392dd46ef8e0bfef533bf0390240ca1e376e35f7d7ca83f9b3473d5a6eff33debe4bbb518329fa8fcadc08f26f8a3850cb1d099024b312cc2e48f1e627e62807baeeb3bdb94754575635ea4235afd8208f}
\pessHexLine{255ad2f5f77f7b964cc61fa7d7dfff7dd429794b33c11aef33f82c9962a5eb21a2535f7346ade5410b7be3cd3e9bcbacca25bdd61424eb9b61638d8a3a28121af9ebcba1c87d43518b8fbf558d6629bab49ca48da1400ffab29b52a213819132a09ef8692b9df110c805e59c26889ca5aca8e36482c391d2b9bc3cf526826c01835dabd3d84f959f150af281510f2a6dc2e43c1f4ee04e68f7b1a0f7718fc570}
\pessHexLine{04f7533574c94f24982d1bccd8b6f023e7bc42fa4ceeb005ae59a52fa469ac1f5f31b81bd9b48647fba51b809120745a4cb8d0ea7ea8e4d9e0b5eea0de39cd4422705f3b81be7ef336de4c04928090a3e7b553f46813742e1686bd1fd07f8949cbd1a9d209c7b256fc6885570aee07825588a2c00560bfddf1ccbadba5c0e156c2dc7177dfcc1655956fb3850f9c40c8c3a65241335c9b84d5197e3b511755f3}
\pessHexLine{d875be845f3178b2bcb9168fb73ade4694044bf013dae47f444dfee302d9e0a898dda02716a6f11d6d9c4981abb1696ee2ebf6edecb7be4f0f36bda74b7b01753d378c1aa98f0627b702e9f7f3f6ed9966885b619229fff5bf4c3654e9e3b417a577ff70dd14771ddf4ac034c40d4df6aa55387b38ea3fbeef60ed5ebcefc3609fa088678c96e78a3b78115424f6292d1068385ab8d38e8cddd854b4416a7e83}
\pessHexLine{d718d4379b6395d14e0942f71893843ab0102f58126abc6b2a8b5f4ad6cf42409f302fe16db619413aa0468a2f13901993d07938af349abe82012e120859ff7540f73501dbfa9acb0fa0789de96ad6bb4e9d47579841bbdfdef21ab52e547163fce44279ea38e549982c98dcf57b38fd744de49b95de191f871cbdfb216a93c9f5b77f69813a9f8aaeaffe806e7f7585e571e49da9c3cf519d48727cb47e3add}
\pessHexLine{7e3aa8eea73bcb84997b43cbba7030c34503cc52db51457001d47d7fc12bab80c152acc6a4ab1567f2fc68b2675b54fb387401eb3a420e330acd642b6ba315084ef29cfb11fa845c4883474bcb24f279c73bb2c6c0822940f63bf88b9beeeb9f419ec3e3ed447fd789af48607c6f725766a3b02ff6e4ef66b0ee0c17420f38d328fe1f7120f8dc4c7db7e8d4f1deb9be7f60cc8621b2433a3832e0c583ffddfa}
\pessHexLine{75dabf00504b030414000000080000002100681d54ed210a0000051b00001d000000486973746f726963616c2f4d6f64756c61725072656669782e6c65616eb5594f6fdcc615bfefa7181f8a92da15adddba3ec8565a4bde20461d5b905cc488b0a566c9d9e54024871a925aad9d003d04867b4b5bb4b7203d04680bf4de9ef351f449fa7b33fcb7bb922ca7681448e4cc7b6fdefff71b5a2699d205fb4ce685}
\pessHexLine{d232e0b1f7b90acb98eb17bc9017a2d7bbbf7d8f1dcb792ac26d996665c1322d66f292fe645c8348a54ca68cb31ccc5cb385d2213b7af2b9c79e302d7828349b89228844de53a960b911c5ac28433b5d3259e45809c5a5c7c66510cb50f014cc09a7454d144524d81cfaa42c53b9349a25a46709c69c19c1f6789509ab1444f12062b15219e4578b2c88b89e8b1cea1aa5068cf79a73f0023bb4e64bb6d060a1}
\pessHexLine{f7109446449985bc101e3b12b9d017329db3d3e49405228e8d06566ed83b4dfac35356a6b0c863af60b4688e0c154b55c1a6aa8454b2672a0b16a8248bc5a52c964ccd8cbf48b4d2bd505e48f3cc35e834d7cbed58a4f3226a3d5888b9d0f6182347c6583e2f795a9409c3f39c5c27e632cd7b7c060fd0a1d0c7babef113046cdfefa53c1179c603c10ec7c7c7de21c77695083d90a6702ffe846c5fce5f1a4e}
\pessHexLine{a573bb71008f2d0f9416ec3742a7227eaac89decb8e05319c3ae43ad66d08c1d40431e14fbeaf238c33a7b2ad25cec83d23c3c89e748bf224a9ef305fb6c39d5321c5f8aa0240ded3946a5571a09a56633a32524ab99b799b9072a2f7abdbcd0655094d0ebd024ec5199b24524b4e831865072b6cb9e98585f7df303966cfabccc72ac5f7df31722125a9a401f894c531d6cb34f651c9bd0699305f0874d174a}
\pessHexLine{e13440f4721b3d09a7f3b8f27495d870722828c461190852c6396701874b28f6e64c97399400f6855dbdfb13a9e6765e1b43a0dd576c87ed7dc2aebeff87b1c21349562cbf80070f6a99b5f041fdd01f5e7dff4fc37ad61f12732c4c355fb0ddbd8e5e1db58c3a676069fec379c4e19107bdaccca34ae733f63318b44b0abb0343d138b4ff808eedc16d4892a43ac8cfe51b51b9a0b57ec376e7acdedca58356}
\pessHexLine{5464203f73ad2646da1eb48025d3251486d3117daaf833b680578cd96f845664b79ec5e63d2f8300fb32a2c55c26193b69ce18c868b2a1b4427a7c8ccec67337e8dd26dc1eadf687fd075b77d47f4dd5c99d8c79c45422e67cc3a63992e02e36c9663ba247c91ec38adb4da4d09cc8c93d588805d9a6c8ddccb4faaedb660e8cf8856051de26aecda7f67043a517ec04e68d6391dcf33137988f1f07c54a1b1d}
\pessHexLine{3ef8465ca237b148ba13c369fca7d278d975a22db44aa04fc95f11533f334fa9b884905a49abc0d5bb6fd98a12b7380b3e8a1a65602de96abce0ae8a47bb4fe79a8d9a985267b173e1c88edcb7a90dd7d7cca14ef729fa6cda09a76ccb0a0be44639836484f5714a0d8ee6394a5d0e22d42e1331c6c68e3d256b9a69e788739634d971cd716bed2561ce8aaedc6589edafe30ba19715b2407335f040d2b00e78}
\pessHexLine{aa52eaf118a1690a9309015c87154c9fad33dceaea6b119020e89be0f45ae7881e7790c5e794d2a47fc2aefef0034bdd9b5d466b499df4d43ddf906d4eeb13328ed789ef5df07872cfd0ee18d16fd8d5fbbfe3f763f2d8ae956b57f660a32392a9089fd1b460d047bad7d44bd849cce654cac24e465341fbcd8ff464febc20125b333105993443a021352e7c35f3abdfa2a2c6f1bd951ae8866b10c583ab777f}
\pessHexLine{b6873d7d5608926d331619f32c2d308a54e8db3855f5667378c09a5d7ba02dc90e011ab39915940b846a521be78590f30810d14c9a99568999c109f098963c460187352845da585d6203197b3527e2765a8f653fb130c1b7d24faf4b990b110054aca5ccc90bf125b5a6f3c95d12a6ea8c336445933a54baceede902d22f816390952edbbb49c475c9d2e1abb3058cd431241e7996c1250e9178408e073c2f7c}
\pessHexLine{71eed78f7236fbb94d18d74b80766c4239ab05e458fb3d0a1b8a06c7a261b9dec81b0d9ac0d2af491b40cb9957f5c9f80597319f22d18a48ab721e29e0a3a20db4a8219fc5a42a25585b1686839a0f8d080b82d8dbd7b0f8d53213880b1c53e089bd466034961b9c84c808bc374892bd76575fe12ad8ea084f8b8214d42d9c703dea430258fd64c2de0631cf736a400621a29fb5f37b6079a93eacb166bb91d3}
\pessHexLine{7ff875aff7eb13aaa609abd3ac35c4870b0825de60cfc95311c8901c303ec77b356d3f6ca3d371956630a63a668f89fab1ce128a744b3d6804d5f6571a7636acc1d57a072575ac42eb3efbe93172a6a6e6beb363cf89e855785f40e6beb93d4daf35b1dd779c4e7c2a51fd695b18b615d2bcbb21f49da31a26422b05ca3f7a4457ba740ef80aee32e7788ad8579f5c2bc8f8c12a609ac5b40126bf2546b3ef5b}
\pessHexLine{c616854c59d4f4d4cd702c1add7c4a4d1f2a46d1b541b017baff250ad56da88e436ee2704c626befe4343d1f62fda1b12f6f1adf7a7456b89c6e81e46d606c9bdab4d95882fd1fffbde1962a19adadc2b8230734ec12632ebde08547b892869c3fc0c4a942b852a8c68215cd2a80d50ca597f5d52eef7e11a9060a83a6998287e9321897e6f64ecdcd106d5713caa6652f433bf1d8e9f894f04da8cd978dea33}
\pessHexLine{47037fccdd72603f1a2ce9db4499daa95b7f3e519a07b1589f5f86d95f9f76cc49eb49e6ae4cb2ebb04e44778173e094d1efd22edc492850d690e7f663c479b317251d2ce49baf1cc0bae477cc0b9af6a9f00db2afc7482accb08a32d71b365242124203cfef0ebc517b8ab99abcff3d93033634f1a28b45c3035ab82aa49e291a9e4c6526c1d4e5a1cae00b93df612bf210228730b6a65b76d07b1ea985d9d8}
\pessHexLine{832f120b3ef6e157bd3c12b92a7595d2b937358b8034cd09c9a4926393b0c658166f010293646bc2b995bb3a5e373cb93a7c331abcaddf741b990658349b8bc69714620b136a9f490328f40d18a4113126fa959276ec07c2e384c7f1beba6c0b32a715846541c11a1a786703e292abe1a0aa9b50142f91df3ffe0be03a0d6520724aa2cba5475ef91b5b5d1b1152aebf4480f78fd0fceafdfb35aae180125aae}
\pessHexLine{80287613f1689318fea9cf185773d2b3181201432b001b49dcb1b8dd19ed5263bfff0bdbfa70491579de30360a8f572693f3cbada43fdca53a34dc7d182f0ba2a82e5158aa7478b0e58c1e8e860ff0d749faa396670b503cf6f2730db5465be692f09debba5b4eacd05eac2cd7ed28d069bece5402f365748f81d0073b5bf83d74fbc387d7dd327ab7d5fd2d55bf91abc3dead796a07325077bb5d637058b757}
\pessHexLine{a1cd86d05cf677bbad1a4149d6bf065457a086ab9ac57ae5d38b8986b51cfd75a6e2103a360a3eea5eac5496375f513ed4ad3ebe57591deb5eb4d6ac8c93efda7710f8bffec756eeffa9e7dcada9dc7a4be975faca4feb24ce9a8fdcda899996cae4d90d373e4679c761ceea859a1796b382c4948dd4c16bac57b72bdfd8bb0a6fc6ee079b85ed79d7368c1b649916e3dbdfa413f6313281657ee50feaffed07}
\pessHexLine{5d001d328357b7f58dcbc58495e6c3b431cf04f0e33846354f5547abb3c0627d280e656b7afb33acc02e8737896870f5ee5b1e863eb08f0a26e4f068d1159caf09b698ce4a5e970de9eb9fc7ec4154fa7410218fb5c3f25e8fee739bffc2f15f504b030414000000080000002100cdef4347260b00005a1f000021000000486973746f726963616c2f4d6f64756c6172507265666978576f726b2e6c65616ead}
\pessHexLine{59cd8ee3c611beeb29da377244733dca1a30c61927b663c306ecf162d740161828428b6c499c21d9149bd448767c8a6338390541821c0d0406923c41eec99bcc93e4abea26d9d2488bdd782f12d95d5dff7f5dcc8a4ad78df824338daeb344e6f1e73a6d73597f5167cbac94f9e7d2dc9a51760aecd7babefda04d97aae960dec7a19dc94cfc69d9a8a5aa3f5132cdb3527db9aa9559e93ced003f97cd2acfe6}
\pessHexLine{f1fbf952cd6b193fd1f9aed44506e41f6df0f32bb530a3d1a337df105fd42958a977222babb611b24c856e1b7ad495aa6593e9d208bd10cd4a89c2f2258cce37aa8ec5a765aab6a260296ab550b5683403d62a6d13958a0aabd99691668d119536994598950ca79d2284c99625e0998778f4256d592672ad2b91ac64bd5446e450116040342b978c550a129f584a642916bac6b6513511116aa3ca516639875a}
\pessHexLine{7255a8b26181c01f38337835bcbbc8caac51c2a846cc77c02bdad2408b608828c6e2cd47a35216ca543251e2c947cf9e75167ac2f2919d46d056299e48e8cced8963c616832148fd6f8aa7b0a0d52db6856c2cb7650a3f680605f68a8b05e9c6b40b5a35d957ca697234886d9525e6ba2d532b5ed91673d8064684a6f20c8f89ce73951001a766a6a80c8b9aaa450720be2e44292ec4fdb77ffd4604ab028f85}
\pessHexLine{b8ffc38fa20c45303778fd8c4cf281d679d8bd041f83a52214f7dffd597c4c6cb9251cf9efdf08d34888df8aeba9b87c4f04f7dfff3e3a0f7925131717223358c6ab1039cec1468db8b8ecb90103209a19068065e7e63a8be1ced33748ce5204560b22501038b5de893359c898e2f388ff26622cf818fd9b3857e5b259e1f99d90f1aadc28119c3af076381a8196ae55d1b1352bf0fc2a8a0a6ecc81b2b0b6c1}
\pessHexLine{9253d305f3b111f7df7f2f827dd96f4c189f43b57fc1e6efa03202b93191af894bd1d4adc2ce3fc4811ab0b52175ce7720008bb7093b0cb8b9cb9a151ba1cc72b28b41bc886b477aca3b09872d0167abce460ca6cb7cd7c34624550c85cc087eca50f3dd2c9106e1bb82880f186590fffc5bd477e21a413853eb59ae16903772dec3d8ac6123d0b63805f383f30972a65b212459d9d41ad65be460f9fe877fde}
\pessHexLine{44381dcd232cdcfff0afd04132acda4aa8153059f4451d67652e0014ad1ce851c81b0b590b1fe903ea0c68393802e7611cc89ed8ab1f8a70445dc82f2bd2d7cbe9e6384676fcd72e26f8686a89cc427e7642a37b671f8456a24df353638b090708736cdcf4f14e080a4a5a47226cc2bbc1e4ac18bf139ef567c6e7af357a5672a328262e692d40f9be3b648faa1121932ec838b82c808d2fd11aaa8457929667}
\pessHexLine{d035a804eecdb4492266211269197af432261867e6b3e630861fa2473d22bdddfff1efa7e29d88156dced4acfb992acf1af1f377dff3c0e94d176a29475c5d5295e854bd5a7139ac0201738bcafd549628778597972dfa19b24cfb8a44acab38f6980ea5db4bdb733c531dedce0bd4b6119b91d3cbb53d16795521eace455e2a2b64e5bf2eb2bc51f5f401f7afecf94799dff7e4c2f360eb578ee9ce91f6c2ee}
\pessHexLine{849e41d97a65683b980fd16834c2acb205ba296dfb3adbaf6c5cc7d82244a83c27ba40af417418c6b636d6dffac6e32e4be1fdc1da4a1dda3fd73880f711d77d2a2456b23517febe61e06ea143f168e2421f857c7c1ea18e8f1fd38a2df0e711b6a1f902bd1905f20c52adc142522b49baa0779ba6c8c5d36c33cb9b9951f982e56767b6aac0912c559efb31fd99a954b2274760f95ac3a32eadec9fd9505f73}
\pessHexLine{ad1eb627978fcfd671ae9793f1a43717e57b86a0206bcb057a7de16371201cfb3839235dae0996c311ff25396b9f7bf4bc91c88ec8c09b2841e6edf5d6f1dd29ef0829ca0a1bde44ab493e11781a0f49d797fc6845c0ab2f9f0382292065e0c385e309232531c0944d265e25f39288936646c9d6aafff55ad2ba75b5738d3970a35f47b3ddf7e3ba4c5444cc6da8e986432b99acba4b0c7c4052e0d36d6844d7}
\pessHexLine{1e5c4d7449173b0106db1afffdfd435294785d37687e5df4115fe3c95e319eb6e5d1069b178608f15bebeb69df595f5cdc9ce8ab41af46d5b17152c7a96c64d79fc58d86bea829dfeb852986bc325dedacc79ce6fa58b7eb72554f9f6202b50fa951048bb6a456f53d718c9dd0fa927790a2e5ffaed0d5ee6879de2f74d5ce75b5b2e2b2181dd649745e500f7e261175b4335c4ca7effaf58e6310b744dcc782}
\pessHexLine{6daf0dce0bc1cacb10be3507103ff9c119e1685b13ad069960688e84804c7e3d0d3bb36fcd2f83d9c5c52c8cdeeab7b766d8beb8d899e8162af33c83ddc2637767c4adb555007878414c89f43c9e84d1a12ff029973e4e0b6991791400ba22f3e34cdcc85b542e3019a735aefd2b67ed07d013a4fec767db175a1d904b55aa9a0297227475c20906e49e2b6c49f0a153ebae2f0e03817da5d0029f4042fbdc7d}
\pessHexLine{dd7608f612aecc23aaaf2eeb82caad83f1bc6e4018113c7b1c6987fb2ccf0b494f876bbe67f6fed8b1619db29f3cd00cc50e6bbc9a8cccb6d2dad82559cc33242a9166852a0d6996cecc739ddc46f438f2f2230f799a3bcd631337ab58b732a53152426944d5e809128dac6986d44ed6b18447dc2f899aaa8ae1690e71c0c14e446961ae51447222d98d2e68f2330c2e80a89235dabea16fea6b7020bb3b36e7}
\pessHexLine{cefb6f7f7cc9a8a3c8b81b5a8bb55b2a78293e77af35bd565de243592f84745b5be3a5db879dab054adac3e883879f8be0d4ac2f662388e0c1b430ee6c8622c1d803a046e0de2162eb18faa2a95465c6403f19d3d664fcce5980e630fc0deaf05b5e4c3b6dba14ffb22aedb3493168a4eb75fa3dab923b9673cd8ab2eb7c21fa6922db1cd3790290bf30bf1c81765df3812dc34175622c7e36e954d6279fd322}
\pessHexLine{bfc03df856c66ac05dde5e478f7b0909d1ababa769fba56028c4711c92a93975300abdf8b8a43101cad7b4a39770cf0e1cdec1a32427aeaff4134b07c0d743c6347a9da64bfb34d873eb05862b30bd2242b1ea9578d0c4aebb0df49750ac6ba9cf2fd94476e8e21ad819d799195bdd0f90c1c67b7c896be72dd3ae31b7c1351d30fa35eb4516b5b5cfd1efb03967886cd4b28699125ca75454426850f58b991d}
\pessHexLine{b6580995b1198682790f8db599bbc91bb32733a47dcc77c2079bc305642f61040c1e8ef7a4f34d111ea412a6417295397d6440f9740a24721128f0fc806a291815417156847b2bc5d4d6aa0f28ebbb7ccf9f1ba8a71673e52ecb2957669e8467462874e5b9ae94ad3fd530709779aeef245a77b40949dea6b6c614071752bf06459cb3bb8f0d2c35952beeeabb6f1c36d41860ff826b1dde1ac05804c90a8720}
\pessHexLine{179c47160a45cc9fb8d3540dd7ef5a7cfd14eefae5ae5267df88eb0f75513c53455613daa75328099b4f792002eff46ef6a1efae16a5fd12f0d279fbf28539ec30458e0fe98f46b8e65815c8794eb65978dab794af9f4f09f9db67cf7131f4447eeedd2998eb197fbf20ded7e2aae7ff08d76eb07778a386df5d75a5c8e981d226ad0f3cc58a86fa572f91c087595db05713ad2ebcb87fb53ae2998c82b0bbc5}
\pessHexLine{f70722eb64335dd9615c9febecc7ba0b81b3630425c8bc7d76d5f5c11d33b47ce56678eff6576777a3b74ac1bbac2a44244f0d659a22ea66f4e786ca6216c63c561cedb5a7830aa3c1881169930edb87a2cdedc373fba74be51e16a0651f2b7d373d4c492cc838b0ce7545ce75d539f7156b2af4661dc42a5cae1087f06174ffdd9f3a08698ce681c212dc2e6b9b53f8431aa250e8ee0ba86d50ed17c2d6f0e7}
\pessHexLine{480ee4d56e5e67a9505b85fc4a9b95dcf197b511ca5656d3e74e993eb2734ffe5ec91d32a52c99342d3ccc652e3b2f30fc01947a5959ee6c36e324b0efffe98c531b053dc7c08b228007834702c0cd7d03dc668e8e0af77d75ec8d0eb707efbbce97bd50ea82c686c696defdd12561e977774776770735d5a2262bb94b8a82164f7c6cfd1f504b0304140000000800000021006cfd536696050000480e000021}
\pessHexLine{000000486973746f726963616c2f4d6f64756c6172576f726b4275646765742e6c65616e9d574d6fdc3610bdeb574c4f91d6b66c2fea2636ea00491aa03da45834296a207064ae44ad8850a25694d65ea0a72028d034875e7acca5e82fdb5fd21992fadaecc64573c84ae2f0713edebca1455eaaaa862705936b2d74f84351f305afbee72c91a2e04f9b64c16b4f58ab17accea498874fe482cf2b16ce945c17}
\pessHexLine{2a174c86cf57f8df773cd59e777cf415fcac39d419875835089880b0b080bb8a3803c4933ce745cd6aa10a0daa0006b94a1ac92a282b9e8a3b50a92779b1a833b8c96f4278962985a00c2df3b9c0ad900844d0b81f70d782032f54b3c8205595393ac1457ea439abe2cc2b5589d87418ccd1a5046e050293592d16598d9eb51eea38e3e8070fe1e8d82b58ce75c9620eb3e72f5f862fac87bfa8eaad4b8ca74a}
\pessHexLine{5ec0eea479094f3b67fd1c2e60f3feafc0fec0c525f8a727272793fce0e1a393e0f8e1a3533880a9e7a14faae239d8d823c9475b73d8fcfe4f079a13cc7ced013445aa64d22ee00795f305ebd1dcc2365c0f44b0d3899f1f9c06f7821e1f1dc12b4c1dbfab2b06f5adea70e6a2d6c0e65a557393dc542a45a9352fb6143037d931e96dbdebabb3e5209e09e04fdfb45fde4cada36ffccef36082eb16f3299d3e}
\pessHexLine{5821f33696ea165e6f7efb138fba8df2461ec2ce179624d768ccca52aee1475687f451f2887e2a220af8f335322b16090ffa0c0d8edf5b81418c3a6752de13e6b7303dfb66f23f02b5befbe394e64188a52a74246b970b0a0e438f98d62aa698f91d8b6b903525245269a40a8ed6b839b541974a8b5aac44bd0e4649b01dd02b81a5c79302014b29625143c1eaa662f228563c4df10bf95c76f62d3b5cd75bda}
\pessHexLine{dbe65345acf2b2a9d95c523ba7cea63f0bfc99cdd8ebabeba07ba254cc42da8a399df85748e960588776b7e1da1060bb22b390afe8903ed1867dfe676ecc026bd9f7a346854355c34abcdeb63e24d388dcb34f4440f380e4b30f57f6072be01e52ac16d5481449131b119b41a345b118e43dec1671e303a36fb8e357405428a182ac84ac82cbc7c635e67c6bcfbd7670c40a7c25cad33eb3c7a0e4ca85fa1685}
\pessHexLine{faf2b149cf20461b88b3b936ab964f2dcd10d0fe209b22f0b75acb926ca05198e928b04c9a0d790142c3cde6e307a9169b77ef60b9f9f8c7c1e90df0155250a48647668a349a2c19f5344aba4a49a442ef951948347a6a0e158d018a592a6dadb1c04ad756b7c41d0ead142340f93a3d997e3d92ab65c48b1597487cf0972d65fc8c1e4fb071977d475f6cde7f0a7636adbf0c31882971d3908a0e81097eb65b}
\pessHexLine{7cffdc3c1c4fcf7a3dced80a45174ff1ef43249f3eb5c03857dc9a819cf8e72354876bc7e205cacee4bff83b3d23dcf389fd3c0073703a6355693e7760546dfb7917aadb3c9e395414bb65f3e16f676175b53ba8e24c3e75befbd33317e23d215c74e9c1380ece27c3fc8c62312c46662751cc901b26496609e73cab6c8fd9f4316d2ae34aeed242272c2de03614b500d9449acb94389f2dc3823f40bc98c9d8}
\pessHexLine{9c11c16507e8df1752d039efff8429092b6a2c94de6774581806a15ee7b983352ad602ef2388c1eaa1b078e61747032a3b6a93bb4d606485aaf2a868b06979e777cbe77142f6109bfed150ea4f23f519411ff66b28247bd75cc0d70eb43519c41dd1a90349c27870d0147ce154e8b3883f9b7ea6d4230782f1ab15ae670a45022fcdacbb04bbcbaf2d245d3895bd234b8637d9042ab4c28743a474cd4441dac4}
\pessHexLine{0aaf1ba38391c990edcc752c0e03cee84a8d6ab6124983cbfc8ec78d191399d0a860eb917a69e4174fa25bbcc46e8dbf2f69196aa61d6f2de3acc2f93b66e404f6dd53865760db7fae4ebeef1361265f9aaca3adf72865d2cd267c291b9d999e73579ff1d435c3f590ba914cccf7eec5ae8dae4983e6345de4efbf0df4cde99cb71d3a71319bb84dd4bb42a1589c614f5643b32d1d19df676623a1f607936a89}
\pessHexLine{02137447efbad10ddebb368e9c7855c846cfe3c8b73d7f08fd0b504b030414000000080000002100387327f48f080000951700001a000000486973746f726963616c2f4e6174697665526561642e6c65616ead585b6fdbc8157ed7af387d232d866bd97ef25a5da44eb608e04db24dd0056a28c4881a896353a4420e2d2bd902055a2cd2b7a297e7bc14e82ed0f7beef4ff12fe97766861469d1f66eda5c2069}
\pessHexLine{2ee79cf9ce772e336ab9ca0b4d2f9fbe7a15be16d3547e9317b39745be28c472a05a93afd42293b3f6ece0b347bfa0c73457d77246712aca52c52225cd5228ce972b956242e7946792b04f65a2d85021af64512ab3461571a5743838cdb3528b4c97240a492a2b65a1b175ba21d1165c08de2ad2905e279216329385e0754e0e55a52c07590edd892c64a66929973954ae0ab5545a5dc9901e7d36c8c452962b}
\pessHexLine{114b7bae9762258be782a77f23c56c30c85732233ee7e342e96429b58add89a90783999c53b59ac10e7abfa68c8ee9e64ffff83d79025ae5157e7ea932ca7cf22ee58696a2bcc4d0af94fead8c69ede37b2d9af77ad9f00863e30151586ab9222f8c1919c25e9f4ebedd196779b726e4db0a5079793a037607d03b2f649940f4f1d858713cc6e03e79c07626633593be7f4b42295319eb9e8d873e1d7436f6af}
\pessHexLine{1975d6403059730c1e87bc2b9c3123227f308067ae183a9dc8bc904b876424af70860e9cc91a5ff74f00d94f43d6aa6d56d1cd777f6dc36ea79ddf9cc05a8c1f1af5573da783770ebb088c8d242235c70641632305a7c9ac45322d2526acc163101acb4b44154222ddd0b93520a849601407f462e5be94591e470c5dcb847dbf7f7ce407c694beb9837acfce81f6ef9ce9c8ebe1d05dfb0edd3e9810bd93451e}
\pessHexLine{10622b2ce4ac8ae5d9eb008ef89bfdf1e4199f7c9ae7a9141987549496534ad618936f23359f47f2ed6430287551c5ba425a7829e24b04bbb7b6a4f069cd510e6579a5ed10bec7f94c76a26ac4d398809d55aa1d1f78c844eeb45280eafdbae1d95494b2967f4c670a41e66d79c32c7266ac21f35b3a9fd0f89774f3f1fb83ad134b952d90dcea186588a133441ad334baf9f883d938a5e3639a96d86dd04aa5}
\pessHexLine{266d18620c32660c473e56986928d0218c1e1e05a4433e6328564853b386c31eab88a1e2ec69bd0236ecfbc4d89b93bb6384f91c0e0130ac020a9cbbf8cfd69746593fe5f9003b616bac6ea2b6276671d21d34fd0eda362245273b7ad3bcc2198f8dad34041a3854b6d009ddfcf99f74f0a68964866fb585cf2c77d0ad2c18c6366f5e6514b1c7848f09074c2b84cd46962d429d334c2692a7e5b9fbfd88174c}
\pessHexLine{be0817523f411235d1bddf04b6cac06bad72dee1aa53aade810d56ee1ad5c4f83e5329db60f2c0b9b1f83679eecc08ec658ebb8911c4040393a04d25359312d4484a6acc4e18256b603befb0271c94110b9910ce6ac0fe9cf2a55c889628ed640d47c31dfc3f55726b8339ffc48c166b3a6f9f3bb21c0f3a558113446711722b3a9080218860ed646bba4d23309ff3720ffb11ce7f6f3c3db643b52f6b7b6ebe}
\pessHexLine{fb4bbdd5ac8b54761174478c489be69639a2e02d4622f02ab1a6c489c8160850d0eb2e3b0ccb224ba7083585a2db28d9a35881d34d8440972571e874cd37f33ffec7514b4eeadfcd9634af99d162b93b2ed6598f975bb986f0105effac13d370e45cbff56963f1799a073248caa04cf2b5a34e27a8ea6d93ade2d646b3ebc77fdfbb6f50271e6e59cac8a68976167f30ddd42d402761f8365718a146f36878b4}
\pessHexLine{b725fd27c6b9bc1668a7981ea98c40d694460f44afa90418acd16e4d55f47edb1429ba68b7417475abb7ac8b03afc3acef4e36a6235650ccd3de600c68278877c2d3e25ec76752d915960ca6b0d6edbfb952b45dc3e9e4f63dc35e3c8ccd750a4787aa43b4f0859225dc6f2cd2e21271c469dfdf32c0dc36222482aaade6fcb9fc1d9a0f5a4f1ed2e889d9ace8e2d62d29dd93e8fb8a0a24b5eb8aa9bd624656}
\pessHexLine{8323cfac0577473443c810b76aa9c7a459e52527944c9a760a63e66461260da723f3d77349d867214db0731560dd2e7c4e604fa9dea1287c5e179f7e588cd5f06a6077abf20c59d578155dc1aac22ded27fbd3ab09ba76f71acfbb85a7efe00ae8a2e5d505e7fb1861ad3fc9a92eb8bb97387bc70b33f341bb7698d6d1ab8fa87dbe078081a739a8178b62c619c165acd101ed71233a447b39a4a343f30b81fa}
\pessHexLine{c68c9bb13d0b365c34a483bd75e37fc40c5c7f9f699151eb921abceb87b8f866dccdd81490b2ac76e2bb3752687fd0aee4f7ae6d5777c7956d816fc44c793049ad5596a3e0498428b41f736d079755ca83f6038347b000b743bf7b05c24d909704b4130c0ba49e45e1eee35f5722d3d5f271baa0c7cf7e6df1a23e10f955e2119de6595c48a4beddd706e8a598ef1c54c685d03168aeb238ad669cc079f5c6d1}
\pessHexLine{9ca64a0703b053e75887748f7800daa0281968f2392910c5f1c9388d5246941f196a22732845b5e64fcb4fbbd7da6b1eb217a7538b5a11bed2e61a30da63561eee35f4be83e87e28d422444f9f96d6d1434e27567ca24c89f9f007140e1bbd2c16d798db3a4d76f35406b0be51b8a1797585f649f974dd74d6fc80b3c8960c90cb9656ecc8b5e2aa561cf71cec947f7d59e44b6b05793fff70b06527adf7ef6c}
\pessHexLine{d6e4bca6c905d63ce76930b72f352029ec7112181e1deeb964b0e7710351278221a7819b0fffb237ba0f7fa4cdcf71e3aad763f5e5ad639b4931cff362c96d09b6be280408ff158e978672b9d29b67999605fa666d68dd746fde760fd806d6879740c2f3beae10096762033870da2ccfcc6b1cf212da13553e7d5ba9abb0dc2c974079fb2042f4bf4adbf80d5ab0ed361d87f782335cb7eeb52ae4627a420fee}
\pessHexLine{b2af447d245770d6f8aea9eb1d439baa7757cca00d7c6193cc6d73cc5c691c898a88ec5ce0b2c9dab76efaff88bca6376fb632eb56c5e7bbed59397d42178c9aef37852b9f6a8123dd7cfc3e0a3641827f4590c089371f7fe035ae76f1652c43eff17079b531d5970eae893350129b571b16c74a5b1d017a850dda13fe5f04f44564df5414ca5a4e174d99ba30658adf8678ccddc2d0a79117e1e42062bf893d}
\pessHexLine{2f0577b52cbb58a1cb4a2e5c1fd76e4c3589493369ef03f83ae0079cde37e8ff02504b0304140000000800000021003ce8307e140900006c1e00001e000000486973746f726963616c2f4e6f526561645363686564756c652e6c65616ecd594b6fdcd615def3579cee4889666c27abb1554023bb506147753d0a02c4180cee909722139277445e4a1a2501b2288a745ba0e8aac8a68bf61774dffe13fd929e73}
\pessHexLine{1f7c0d674475556b613eee3d8fef7ce7713969be11a584f3b492a24c4396055fb2f23b5e7ee42c72d2dd9722aa33569e894a3ace67cf7e051ff9ba4eb30864c2214e8b547228984c6f38e49c5575c9a36795a8cb904315261c377360a5a88b081854f56693a53c72242bafb8047ec7c35aa6a208e012c5654cf21272ad11aa0d0f5396a5f78c56d8bd9552ac353a25df642ce4392f24e4ca0b1f6e5399402a2b}
\pessHexLine{10b7058468b68f9270113034e19e97e259899e42c84b99c6e8a2e4013cfbcc2958cef5ba0f6f178be003dbf0f24210280be386e3880d2fe08c95e5f64c941cce448e1be45cdc2dd032096f7851f1795ae88bd3ec0a219449fe9eddc2f9765da6d15beb2efcbe6685acf3af8a341665be10d90d2fb578f3e6ed5dc8abaadd7051e71c03b260f926a35869882bc789780cdfa057f0fd29cce072bbe13f82cbf1b2}
\pessHexLine{dd7beac1ec041e7efe09ee7d7c17d415bbe270ef0592ad334e2e567002cf1d079145bf7285d26a83e07284eca05c57e293f7c89681cf88c2658960066f6f30369e03f8cfad71ed57a41bf725f778a3ec5677f4aa1ed8e3d91568b2354642ad9c596f51645a487c7bff0ac28415e8514fc0f1014f5f41790b9f92dabf603250ceb2285abe423a6238014dbb1f605172c930ae87a128f0c9c31ffe3274ae75c248}
\pessHexLine{299407c950c73ad560cf1b1d9f7e831ee2159c2ec7f4c5f8e4141efef8e7cef3b9813ae13d786929c69ff9c6961898d7b54ce98ef723db4219bcf00628a3307c1d67e2161dacea4caa455eb3e1e50ecf40c3afa4ed09410c2bda3a80281619aa198421ee01e3fe6e6300f246515077e4a9c2c9faaf05f3310cf06a0208399361023b30a862a434fd0095c8397a75f26b9d0301cf37728bcf0b51707a1aff8f88}
\pessHexLine{85acc2a2b85775aba0819680ed5b54c6d90ee3379cc9038c3f007493087d90b54804b9380472a381d2a5dc2aac60ac5ad1e6a80e951145eb2d596f5d524ed66188efd3041f2a734a0dd8bd6e140fbffce3ce970fbffc53bd1b46fa6e4a9cefda284f89f31e07e588834dd8efa604fdaecbb67ed0d17bb9434315f41b56a6a416becfe15ac70d0bcf055741bb5eb6efdd08df6241825c951c5de858efd937382b}
\pessHexLine{c035d121d2f5e65b1f5ec0c39ffe0e117ceb7544a5761bad6dab265d3e7f9d78a81fad57b0b91fd3ab44e2fe1412af6b0d6285ab1738acf0e84daa58c0ca6df00149c6700401f7bdb87d935ed11ca0377bbdcd6afa98198b0735d432db55fbb1bba384fffc15da3b0f8539087088fdbf564103eac24c4a321adc79eb125d3e87d758974793e7800a4c118c987ba1069d45ceb2ac254ea5a600a0896a0ec9dcd3}
\pessHexLine{f5db8deb0214f7354bc5181f5a214c8a1cdc0d0e6c34a0d07b047ed9256d97315bda6c70db8ebadf4c7b3370d7951d0b140e84af8b7c9823297e8675e55b4c9e0cbc4ae94f4b5f3378e04cccd28c7cd9f1e2076aaa33a578232a5b08105dd7c68ca034decd11145c84ff910341cef355288a6a55f12c8620c0e0b795ecc5f3975f784df73052516e830502a1c27206c919594c92cf869245bcc26b0ae599a296}
\pessHexLine{2dc4c6b895a82502bd8757badf9feb84dbfa0db9b75e60f69dd899d2ccab66860c42b69134ae5faa0d089c45a552d32c418289030926a43904d0a46b3c0b421161d1c22cdcda3a3f0e26d1b33144b3d9da614575f7259151aa64cf9b464185d0acf3dbb013ef0d3cfe814ce92fd9a31e5b1e1e6778b5446d7581318d8cb976f41eaca79e258aab125ee015c698df4910b6328b7dedb74f591bda15fd39fd64d3}
\pessHexLine{ebcf61db12c2d2aa61c420cf147115113a99f6faff8a234d667448825ea0e18fd2a4b7b5cf13c2a19928ec50800fdb20a4d9f418505222f5707f3b355478320651645bf864edf03b826c09b04ceb75795d2cec2b83e020b9777d32e09059e77e9af88741598eb0448d425339d2e5879ed81a92f407b903119c1684e6706147b431bc191ef6b7bda95fc50767870456de7089c678f894aa837af6ef7f0d95769e}
\pessHexLine{ede66cbf63eeec9c9ea6fa7bc2f408ac695c297928caa832b5dea4eece0653ed749a2e484f8076e0a3b91e7918b826a3fb5f0ee8241da6953e2b22e8349d915aab488e1509257faebee1744d9c94d47bf63e912a1ae54e5737d81e4a59cd84911c555b2d0986ab9a746d57ed8a527da7bb00050d6b8b7abdca452188b687ba937685b043773c156d9c3ed65b5574e878d50cff08b121ffa3041ea5f06118f792}
\pessHexLine{1b49e0f4bca4246c069b90569eabb9c6d88c6796703936c9dc8af2bb7df3b17bd93c1e67e1d7b85913c92cfd9bf7f8e8d1d9e4f672863e68da567ec6367a983ebe9c91053392dd1b3d280208b234c7af513edc5a554e07a943716f363493bcd30dab3e910e233b12d54e6feab736bf1b6a7b435ad571125d512dc26f9ca33bf40ef33645abd39113408710bbe54e477772b57b0768018561b4d4c19e5aa7e2b6}
\pessHexLine{51c73cf55d587d607c6ac57b6795c51394112a46cb351ce389f6d8e4caee52f3059cbe479b1deef5ec848ec4134ceb19466771d3eb9b982aae542a808b90d141560bd76303cd0c3d118f2591fb391cc182b3324c3ad454f79410bda3371cd9c1efe9461ddb387b26d0b35eea1e6a1e5f77524a1fd8be3842820539d947e5674ea4a453d8915b309c5459f65bc93531c887f9f1cba3891ed2b9aeaaf3a3f610f7}
\pessHexLine{eed8da3d5214a6b52d5d0c9b8171909ddde46c7373b9b7a165880c0ee464c344a79a6d950a0d6e7c72f8948884dd70a013d1eca45bd1e67584d1b2559482b55a37f5cc867f0eef465a1a665eefc1f975f703dc844afdf9114271a4fd22da1f60002ef48eb0da4872a1f5274b634a91c9ba5ca5ac2105696dc8f298f60e993485a0c8d282d16f25a672a369cb0ed6858a561be0a657341345afa78e7ebf68d1c5}
\pessHexLine{2384f49aa35b82d3f4a46e38ea77271908779592537defec45e35433417fa215751f150faf8520a15fe97a1834a359db38572af9cd80a59b18b6c7825fd1208520b6e224c3dc4471984ebdc1c57c91194c2e06aac7269cc18a788f2465c05a60ac7bfe340369d71f73cc19714701426ee84c11c50d2fa5165b576971a53e44a801a273c6e9cc06faa313dba88f4ebebac382a7ef1a75799df9dd61a7bd11315e}
\pessHexLine{fa18d1a541a7449d8e43bfcaedfdc5f4bf504b03041400000008000000210050ca45b78f050000e40c00001b000000486973746f726963616c2f50616464656444656e73652e6c65616ead565d6fdc44147df7afb83ce1a58ed3f431ea2235b4551105564d2424aa6a35b6afd7d3d8338e679c4d52215550a1f6151578427da012f00be019def323f69770666c6f36db6c2b3ea468637beedcb9e77e9c33b2aa}
\pessHexLine{7563e99e3456373215653c1159c6d96d5686ef9ca46c4c106c6fbd4777a59296a990b3622be35ca6d252a5b3b6140d258d506911d3adb2a48653dd6486f8a4d68633b29a04c16fc94d906a6585545409736828d70dd98209e7cea41225a51a3bf164d944c4c7acb0acdb59e1ad12d9d82213a781498552dc90b486cb9c9a5619d28a04feda59c5cae2d0127048e724f13683ed9c11b635316d6d074a546c6a91}
\pessHexLine{324deeecefafc20d748d3327f258db5ba9434e0fd8c8ace5bba292e5a9b79f345ae7f1c7bddf8fb44a1bb6bcba7d69745ba6566a259a53f2eb7b403e1135377b3d149a34b2e27bc214ddf77d59d525ef0bf7db048154c622af4ce1dcd02edd779816cfbe1f517884d7eea9c5d3a7c826fdf5a3ff3fc2fb6d4e652692121b87d4eeebb275b1103c1d510bab3125a70151ab725d66b46e8715a9726ea6430c4180}
\pessHexLine{9a535a707ac819e03de6d4be2d2e915c11d8e7b58f215cfb3ec669255b6a5d544324132151361397ac66b62091b89072da00c8758822a32bc6339786496985a0f19beaaa6ead4f878350f8463fbd2fe6f4a4587cfdb48bf82b0af7f0841ea7d07dbdb633a2c5b7df75759b94e8ad2ed6f07040b88b78889c9bf0fc679291732047713747a734e0aae40967078d44778779ab48d2f8c3374dc356494c43e5ddad}
\pessHexLine{06311abdb1cd3a67cef070d41545b71600d7d06caecc3fc3e9518605de36a17c5b55439817f1ce28c690d22185b51bad4ff8144f7eea7cf580b1886f8ce244aa8cc2b516f3064180f2ea86ab1eebd4e816b6ff27e20ee7b2ba6f43fc647de67078e1bef585f01db907b8c5b86bc8a15936f5ee308b3af1e4b878f5ab48a26954f0e2d56f6eb14bb0cfcf948fa6cee954e6795cd554b4d89719f00628100cf5f0}
\pessHexLine{72fa1e91b054306c4c5d82af87b73f7f27c5277839767dc5270299ee4f71de63a91ec390163ffc0193cede517723b28ed29c226cd141e147ca2b418dea488c9d349eacc1e1f29897fa002590eec3562e13b0267b59899c00049704402a24f07d030df1b40bbe3e10cd8c2d6cb3814c251b707de68f19e8dd78ca84bcb40a201b26c88d8bd8733364090e6ddb28345ca74e2e4c41b5a318884486da4a851474b2}
\pessHexLine{a4f3a0279d0bfa994bfcf0518b1897c19a3631602dd3561d4e4d475e5f865eedc14f33d769d32e4473559ffa36aec4c903a4b73574fe72e8c2879ff197dcc0efa3ae3d1bceda1420b0fcfc2989c5f3e77313899b47ae5fa1c033c68a73b678f1fad280f528fa26cfae1a872e966351cac1bd8c9026e7e9b22b2b0e91f718966b6e5d73c8b5bd4b50bd0d84ddf2c50189289db66407f84c9bcf7121cbd1d831fa}
\pessHexLine{c0473e47d76f9ebf748b7d0beebacce150dc149ce67677179734df4b5f743700e47b778c84cdcd68184b273d676ece56ce5f2eecb9850b06164d6560ec2b965197ae1e1448222f857594b2dc7de8760f953f1b9ae92c46cfc4469ef14ad5bdcbf3977eebce76b873fdfa07e1ceb5b0c0e5e0be3657eede5d3cfb090ab11dfa4afa375fce17afbd1797a70bb103218d6234b8e904a5009cde8a508d6fa88d36d1}
\pessHexLine{17967fa1775e243664f1bfe4f05f67b010e09e22775bfbe6806a0a5c13c361263b069ae24ee071f483355aeeb56eef40206b137c76c5c0f6e337c0e966a107e59ab5c8e15ad43528bae883597ef04a74ab9c21c5b6a8fced4faa99afd5b4d24ac3b001d181078a5e1ba0a69128a3a48c14474e259671d7be022bda49e167c2c6e0dfa9cea78aa7678e4fc28e5762c55e7d4512efb89f1ba04d4a4a48033991e8}
\pessHexLine{6401276ebc92455de909f7420f3fdca8f767efd4f8d178ea5d35737ae8f0ad8a9eebc38e02bdd2ad895c54d48f224077790818fedfb8d6ff0d504b03041400000008000000210010c096c742050000690c000022000000486973746f726963616c2f50616464656444656e7365416d706c6966792e6c65616eb556cd6edc3610beeb29a6372991653bbd39718338719043da187680020d028192662dd6922893}
\pessHexLine{94d7bb6980a00d0ae75aa4e8a948811668fb04bdb7773fc43e49674869ed5daf61a03f875dec929ce17cdfcc7c4359b74a5b78228d555ae6a24af6445160f1081b8381bcb2ebd6f7b1452bad544d10acaf7d048f359a12f47cd5801a812d116a557495d050cac372adc091cca505aba5a862184b5b8200239bc30a038da2509d05d53843baed5036a202d365062dd4c21c9904d6d68346d4685a9123eced1e1c}
\pessHexLine{2c44ab5a6c604f9e28fb20cfd118d847238b0e1f8b5a561378a89a5ca3457718dcf78e2403d1a2de91da968598f43ec8f39e566a943c923903127ae20d1e5487149a2deba762bcb4b28f5fa23bec3d1e1077151e08fed64140e0413627a8e952d535058463035bf0949885d9dbef23088fa19c7dfd86d6dcdfaded00a022e453fa09ad430964724ccb9b1b1bb7c2cddba530e5534530a74985cd21b1394d4c57}
\pessHexLine{27464e31ba15b2b7db9b511034845bd56d6745562170202e03f0eae2bed7abc2e9230977e8d763226af008b36fbff3d8f72ad1c0a7949a88a202088fe6d103f3133e6b1d1fe1f9cf20637624a3c4d7d2048ea21e642eda160bcf1edde1b7d97c87ce4038ea1a2861fb1308a93c08842381f7a08c12690e548d74eacead0572dd190e37f2cc737551317495fd4f515f20f6f84bfa7723e6f90976017ffdd0bb72}
\pessHexLine{5c944926b93696a0120a6a0aa5b1be8424350eeaff98c55737e3790daf3a3a7419ca6bef65e4a2dbba4cfd45e6b60da50d3a6663e8f4035575ee2677aae3aacf26e44a655650d8b30fbf89388d4b31fbf03beff9b01c5d291ea7ec2f95a35152b7e06e264b3c1554519eca9eac7904024ac1dab506ae60b05843ad95ee4f5f5121961fea3fd9182b1a921e61c9438edaca91c422689521dd3b71cde524ae5263}
\pessHexLine{d490b1eb049e93a7916ca445a8a8ac05c521ad993b5f63e76499ab8284426874571b923960ad2b88016e0d03c250006ed38e15f16a3bddd0764eed5d758665d709e45029990796f61a9c164ef6ae939d5a9cee8b427606cedf0ff97ff1197e815ac1f14b9f528d459723277576f606c4ecec6c6c6271ef98bc945a3487483bec6cf6ee97f0926245bd3cf5e555ac2a441fcb89a8e4e05ec644137b5a7465c511}
\pessHexLine{824ce8e4925b4dd1cb25db39a8fe8c4563f1e2824c549ccde2392dc3f5f770c832da2619c5a1cf1d471bf7cedff3669ff32d668e2e05aa499a17bba76e0411696e067d8e34022989e1f1d6361136362c05cedb3522ef3776788325503a0914ba26b9f7192bc0d3d583a2b61c55c27233cfad8fd8dab811b4724a5ccaba7379fe7e6ebacba67e4e0c4de3b1dfd99abdfd315affd841359d1fb4bbc4e8af6e1f1c}
\pessHexLine{b765bc9b8c1d62085dab97d1ecdd4f1b3ed567df4017af9285e168af0eecf34679b886bd7fc3dd3f668e0d33365c3d8bfa13ea6888eb86b1069c800e792c08d296276cb6d0cce910e0fc8ac5361efab56fce01b4ef941e3a97725fc1c34559afdc9beb61e692ed52bd3c9913922dd383719900a0414ecfac0a534b171a48217c92f89ff7be5a7a2cb97711bdfc9c1792a8465d1dfd297bbf9ffa9efbf30f280c}
\pessHexLine{3da9489ae98e17597c99e378faf22eb49d29d35c187b17f4185e14f224a5cfcbc15acbc69296953c49bab88c531a247dc5fa41d14f14cf3dcf92144f2922432345f746de44135d0df212bf78854d1d132eda0cc26cd207ba142347e8c784b493c8931cdfefa318626ba6431226c83a4d2e4b26f8614557b8f77736a167ace514fab726d711914785d44c21f46fa9d474ad7bb7bb98e86d9445ec5b450be394f0}
\pessHexLine{948bc37415740e643e4b7bab78f54c2dc1390c02a4d52b8ff3bf01504b030414000000080000002100f4b9ec66a7060000ed11000023000000486973746f726963616c2f50616464656444656e7365456e636f64696e672e6c65616e95584b6fdb4610beeb574c0f06488ba1631d9d28a9dd075af401a32ed083a1104b7225ae4a2d252e1549418f4590dc8a02458fc9a140db5fd07bfb4ff44b3ab3bb2497a2}
\pessHexLine{94a6011cef731edf7c3b33b4582c8bb282cf84aa8a52242c0f3f2a6452f28a7fcca5e2776cb1ccb91a88deb16fb812e99adfb234157236185c3cf800ae936acd72888564e50e96660b36a2caa0ca381465ca4b9e8290159ff112365cccb24ac12a8011fe846108213cb81848b6e06ac9120eb79fdcdd85a482a7da9c41b1e4126ec5f3a2ba4e12ae1458333e650b91eff4f9dbb228a6e1e746c76090f2a935e8}
\pessHexLine{3babce5bc115ec7ffcc537bf60fff267f8121da3c900e0077808e327703fd16335bca4d9eaeaea40c8e87ce5831a0c3ebc5708ce841c2c4abee8ea8a722e67e83daa54ad52af2b0af7fcd01c1ce3a931c43b542d64ba4e2a5148bc39e392972c172f08ce153c7ef4044829dc770405703e31fe2645ca51cf574c7dafbdab1dbb9f902f0ff538468f144de3b02abe66d57074aeafc5cac848c54c54ca81a8fe4d}
\pessHexLine{520d4c41d4052a98d3dc4b79225090373f1b8d2f7dffeaca8a42d0e61723bf0f99d96fb0523077b06a2ecfff0f4873072423c1a053ab2457232bda55e865349c3f1e3d53a45d23e29a309ebf8f6e62bc06e5052f0bc2441b524864e8fdb2d844b43c015641367fd43592144e1e41b1e03366605d27092a10198ac10580726364d08695a1d71d158eac002f6ad491743b23d69fe8f3f12e4a98e20a32729842e5}
\pessHexLine{40964df4c4983138889301656b0946305980b6611d427d64eb8fb747d0dab6f04891133ae534d7d3a4900a6264a0e36ec69e73fc2f9f12172e5b92fa17a3b11d1a1d0d6600c6afb84f018b4880740f31a9448b751e2d8a34523c9f22fda655409a0e6992575d6f8d734891c6dff771d2bc8a937ef66c36a1d416df14456e1e693465b9ea2c54e59a0794bdac2d11090f5a821c09237acb938aa791cdd36e7272}
\pessHexLine{1cf550204eb6cdab43df0dd3ecfdbbf5e2582a83ed7865a2b47d9f64b6edbf9622ae9890440bd23fc6ac85725c1ff94a3fa1484ca7214285abf533d27875b3a263eee4f89332d837863841d342f18da106bbd1c6ce5eae294a3612af487a28e4bcb9738c8f272d6c1e6d442aec332c6d817d00df62158d85b68778574c418250b02c915c2865a7cbac5c2f62acaeb85957e0985ea7e41ccbe8a02aa0e4784171}
\pessHexLine{590193bba61ac7bcda700cb98e029329c800f7927cadc473aeeb329585a52ec6e06d883275d5f4dd9a3a868d1a0e0f79b1513678a1122f78bf0618b94d0d382d5e63ea5933f0d8aa290b8d8a615799cd0f067973d179e2567152ac118fffd42be4724d25c3d5ef87092b53d8bffe0d46e75e6bc5a57f3e7ad64c9bb740095c8b313a838ee7fae5e24240a92929169ab26cb9c4d012b96835e73a6f9584eca026}
\pessHexLine{1725f15655ef4539c947b35fd222dfb2045daefbbddb5260db15265ce4c499a65ea0e4878f257ae38755c990fd6d25319d023684338c767ecb44099e6c53c9aeee41fef9b5499eee9c20c153e16558b1ef91b7018e47767c20fbaec8d73a7f9c8e90c7e2bebe31c117a386438ec0fed5efb4333ab973b97ffd960ed0bc97f7d00a3a72b61af75747672b875e6531e7c9bb98e5652b0df18a5c80da07dff02d23}
\pessHexLine{f8d9fed5aba3c4c37d3a1fbf635f722de0f5dbd84ae4a46d491df4177cd73d0f6c7c6223ae1f402f1eb40f5e87022d921e0b62df6f989ff30a99a713843d61177509972633d87cba6425b9e394a38cc6db93ae5ed964eb6d6b06d591953aa2b89e96c5d259574d640f6a5ac7f5ed61845b05435be75ad18dabd68b6e09057472a87df5167c11193fa88065dbe66d75f3a036c1e983a8201e73d0cd706ea1a483}
\pessHexLine{018e278e8cd2c8e881e1ca68ae947c2a9042fb377f64799095c1d368ffe6cf41b7ea35fd04e6292e356ec7da82d66e17b02c6fba5a6d381db182223a131c762bd4ac44e885e97df56593c8b29a3ad76494e10fc3957af9a65d8e218beb654ea9f330c4ac1762565bdca343dc3b1b3b74d0065e639a19856ab758d461f6f0fb342ca6d4c161af401ce0ab9a0337749aa2de827f1d5e0637f8f3346a22f0f75f54}
\pessHexLine{b931bd2bfc5a366d4cc6e48c436dfbb8368c806a0e11d034d1f0f1ac0d65d27430d85d15535d6370642ace14e1c5675ef7cdb4805f0f32e139ca70089a3212d2f94e68806bd4131a97419205fb973fdde8b17341db959a3eded43d4c61b64bcb130ce8b8717038ac65eb2775943e1086be06debe73fc871fad103722624704d2bf862748d9e4e04ad3841ed161e2610370924cfd6ad192076b46fd15c76cef7f}
\pessHexLine{f22b6502d8936189c65e74565e9758aba76b09fae37b7e86290bc33aa087d8fbebc9bf504b0304140000000800000021002f903676410700004c11000021000000486973746f726963616c2f50616464656444656e73654578636573732e6c65616e8d58cd8ee3c611beeb292a8720e48e86bbdea36005f16e669020fe19640c78e1814cb4c816d536d92db1c919499b000176b3d8dc8200868fbef8103f41ee}
\pessHexLine{c903cc3bcc93e4abee2645cd6827f11a2bb2babafeebabe2aa6a65ea867ea76c636a958932b910792ef3df4a6de599ce4cae74311a3d3dfd057db994644525a932795b8a9aaab66cd4aa54996ab6243799b4965a2b739a6fa901b3168dba96746eda5ac99aefae4a598f94a5dc540aa77bd65c2e580c99857b1559d38a924a58c524d11695d4ccaef0770159375215cbc62674fa74a461935d894cd2c5d9e5e5}
\pessHexLine{d0fe9159494d36c34f4e2f54f1c54ad6027e5a7f70a1ae4df349e6ecfea3b42a6fe5b9a854b975822e6a6316c9ef83c20b81bb978a3db8f47ed04b51d7db97a696a3d1aa56d770876dc77b4595b036cd4cab1b7afd8a26f4e576259ffc99aece613f1ee9d58c5eaf41bf7bfb3da89fcbaf656d683da3e8f60da8afe8eedd3fe8ebcf4c4eeb982623c27f672ebcb069a14a998460479e1a029c1ce4e3f64d3c0d}
\pessHexLine{6c100ac5563649abd5354da6883a846625ace494e3b9bea12bcf9dca756adb2a5da8b9ac534f9b81a3d50b53e6c7edf8b019b868b755851fb15a21b0c10e5660db391e29ea49fc9a3a0bd31817102a04a5a69496355e9702a5b44474a2812f09ac68908a45ab6943d35fb3ab9b691d4fefdeffb5f7f39e6ef827ab55b34dd562912e4c2dca32d5a6f94c5649b5aa1dbf57bda1e5c6bdca0dea1156f4aa2b59a5}
\pessHexLine{aa1285e41b74f7e33f37e3c18977613c64f666821b22e3e4f9dd8f3fb38716e54457cbd9c3fa999b4d5a4a5d344b7a7d63e1f4a7dc09ae5aa20d5e5fa07beaed0bb3a11b1b734c70e1856a2c41babf37bdb1e10971802e161008a9599cebe33a95fe96a203852cfdbcd559a38c46337c2b33d7d3d16f3a8dce8010e92e6e5b5af619b7a8848605879b57335ce1ea5b0a5d40d0d0f4467c27e9d97848ca6bb3a2}
\pessHexLine{67f174cfb77dc8b7edf94229734c9f9e9ed2570afe67421bcd754eb55cd5d202491c305942f61ddc28bd6a1b9c3a08b063120d300efe6bdc458f8f9051681135204d4a80cb98acf15501077562d54ee2b5a905cd99d1b60ba09974e2515d5ebcc7aa1e203c8486fe42ae1f843d0af8101fe0432df3360398e1e8fd5f48dcbd7f7f63c7e2e31e26e6ae30ce023c048fbef26009919329383963777ffbc9f11345}
\pessHexLine{de3a8a560e37710ad08913389e9f461f3874b50f22e3e71fe4f6deb1bf7c14664ac941c5495f9d816899e82319288c84d37bc8827c5fb61545dcee2917a6d27b49dcfecfe3479c0e828ba32d34252b4b94a8cc59031c1914618f3e9c92671faf99fb73d1242b63d14ba996e98ef313f93c255a220add9d4cd8e63b0ed1d1b62d88c901e9a70c5e03d462781064346aecaa18dfbe19636222da63d75110321ef6}
\pessHexLine{b456a57fc7438ace933af7efdc18cebef1c0417fc46de48f422db053fc9e229d338c728c7e070bec80eb5b5ad3a6f7cc54d571b7e0d52fd7539e6568e06bf4ddde276ecebb777fefc23266d79925856f2f419b75d2f13f6e85f670f5c6a1669d6dc366458b09e285741793698ffe4e3168b7ef265395c74e6374fb7632edd4c40783b0c7b51e9d529553d4dbb4072d0865d57bd779b24ffedf6eebe67074dfd0}
\pessHexLine{6353f930ef430de3fd56d18d1b1f1895a33aba7c5dcb244c5c672a4fda39aec0afcd3d80590e5064d3a1086d2c4f67e0c3a66bac27eb81714a0380386860a41be51a98e84f84b263c7d8f640c98c46f3309be2de0c25e68caa59e0128711d63fbe120f4f1b3ec51d172e011a0b5ee2297255cbf39465733de099f703117702dc48f5a173ccec3e331ff48a2370ada3cc536c2beed9a08df13c0b824c250bd105}
\pessHexLine{71dd9a46616c7cb0dc9fae11303d0893bbd6764091ab6b407cca3f3517074599ab8d281af4240f8143dcc1a0ab058218ed930886300282cbbe58aeb4f301f63b259878992c3932ebae2cdace170fd5670e68dc52cbfb323892b082a76e44d6d780f302ed6e81d711cb2e9b94d13985c50b2c687d4c02aaca6a8e1bd1ee5e7ce83f3f38948e9e7f6363bf2804f776c947747242b92adcc8c4fb736ebace4cc9ab}
\pessHexLine{c8d1d5c36b1a56242f1d18bd24d7836d0f2b6a8efdb471a47fff2b50bb25c7ad20f79bcd491eeb01389672d1fccaa5a45bc744f251fc28c31c0c21e84105712b14f52775112ad8ad2f3aeeeced8d43a07a8bbbf6e5efadc93e4ac24769da13e69e3088c7a35eb969f098571f6038e6d503bfdc0eb6f7ebd00c7c4972071cfae17e95fdb4191f1e775ecdc37157c5bd426677c1e9eb65f9bf8b2f58757c6da1c8}
\pessHexLine{17d60ebbe6415ff0f0f39db09bdcbdfd297ef05dd11b856fc5c42cd02cee302cb8c3b5023bdec98987f46e4a406ebcef7934c5c9c9fd9688a7853b583fd9f7889fa49dec30f0d1f0fecf30733b4e6dcfe8953b6fc0e635759c49121fa48125edba04f4717e7c2c0f279a6be13e2683692a97614d77b36cd67f2a74d0e4616fb4df16e49e27a8ae8c36a37def2f19aacdbc11c8363ec776e3745c2f4a7c66b1b5}
\pessHexLine{473edafc052fd1d1fd86eebffffc67996f1b6fd2781f4f34123e87471ced07ffdaf05f504b0304140000000800000021000fd83944ec040000cd0b00001b000000486973746f726963616c2f50616464656453686f72742e6c65616e9556c18e233510bdf75714b76e25e915d711018db4bb0201cb6833d248ac562da7bb3a36d36d776cf76c12405a2184862b12e2b81ce10bb8c39fe44b28dbeda433ccac86}
\pessHexLine{cb4cecae2abfaa7a7e65d1764a5bf85418abb42859935fb0aac2ea294a83cf64a92a215749f264f6015c72840a2dea5648321725d4421b0b1d670641d560c9a0f3ded0aaaa6f98267b0a039d562556bdc63c7141829be1ee608d0db34249a8552f2b1012189892937543613a8db5d88030801b8bd2455e6e61875ac152589330e96cd437585af78995d76095c741c9ac84640dbc41b1e2d6e4307b9248d6a2e9}
\pessHexLine{588970f16cb118325d381c89ea50c285b851f6bc2cd118788946543d3e67ad68b6302a8af7bdd04ad5f953513aec4c6f479b9f498b2bd449d26971c3acab593dc087d4f4b54be80cbea00ac2fec75f33487771b9102b99d1e24b66aee19fdfc2ffb37902d0a005cb44432b6f9a6bec1aea16450f11f306e5ca72a85963901cd24e19d84d26ce692a71157f67a7b0944448df98533c6b1050d1965f9dc1579def}
\pessHexLine{4f3a46951d615d394c43d729d2da1dbe640d93d4f14ba4a0e9556ed93582c8a0caf2967550f7127630ff984ce1d0a80b2634058889a4b1625779a555e7bc7799e3e10c2e35bb414d8d604d33e2cab251d47e212b41fd9b02f1b9eb88bbc0ac27c440bade77b7ee9b24828416d1ce849c91d5ac1555d560e0e6ecc04d4b797802b99a9992c9fb8ac6f73fbc8d554b5dfd9e139953b73bf93083fd4fbf3ca2a0a9}
\pessHexLine{6f6e2de44b265778f0cedc56b5502d7e02a9ab9ea0eaf9e6b98a83c86f88e874a6c846fda57494c6d69915c65faef777fad50bfcda5dacf56bf8b6bfc3c2ef7dab522e2c7d389e0bd5dc1028e85d5ab1910bd5f43e416fd33b7a2cb70f93c56d37585bf7253265d8d6eee686fdc081f7df046f7ef722a825594bd8bffb6337e5bb29aef7effe74bea1098e8e05ae0b974521ea3a6f3ba0244ffc7837e592eed0}
\pessHexLine{94e3e03ba6f7505abe231f4ebc04d675540c97d164e211cdaf0e585d76051910b10b9f519e4737823db80d194cc6e9ccaf625eb19a0046b41da366903abdf2d183c510ff35f4c6b1bf5472a5cff50a46260e633cb7c576891ad2cdd071620577bfa3a2cc47905c97374147607f7b4b77adebad094d1d405164c243418bf0910aaa1f8176ca37532f55e34f87cec65c683fc226817e2c647f3c01c0c64f8945df}
\pessHexLine{12e274c8239b8ff73d0f3793f156e06064dc3da5a70422bee8372415c285009b10826f6202b876d1cfa07323e773dc3a4c23cdcee6e30f63010f4201c7c6d2bcc955fd8264eea3ef68c018288077596e3593c66f1d2cd3bfff7a20b70c3846972184cc72b36ddb88b7a2dbe1e01e21c2fee7df61846c541f212d0909e77e811b565a7083c63777a07fe96e505304089c67646afa2529539f449761b0071d4929}
\pessHexLine{c19c4e2f545d90a0f927401a142ba7d8eb2c23d005a4039f7d0dc62b1aac3e055ff72489e2e8c4fc61757ca4a43f5a39fde8f0e9f8c8ff473d8f7a24a6c5948b418a7c4971437f7d650e63228adaa066a1a0c74970776c905998ade712b0edec3640ad048d57a65768fc08956a766730d2fbac1534896ba50169286f81e936894f41ad966c299af056bcfb1274e3f4a40bf281c7c8e39a10ca1cb0df5368173c}
\pessHexLine{6ac1fef62d88299c3e52d2d154ca8631e4ea938502f9008766047e8b7837f8a11327f5772e71a8046062b8034e1f0f435e78ee8f1485dca6a7e329468a42c393c4e9cb7f1eb1ff02504b0304140000000800000021003cc8e549110700006d1100001b000000486973746f726963616c2f5069766f744163636573732e6c65616e9d584d8fdcc611bdcfaf281f8c9000975272943546b4910d0b91ac45d64000}
\pessHexLine{0d06440fd95cb644b22976737647b66f8621df02c4868f4602014980dc73778ef917f34bf2aa9b5f33a385175e2db06437fb75d5abaa57dd5255a35b4b9f296375ab5251c68f556a95ae45bb7b9465ad3466a14ebe3957ad2d32b1bb4c45bd58dc3bfb801ea5b6132519f5469ea5a2696446224db19aac2651936e33c598b4f17f1ab5d596d2521813d317855ca4baabadaaaf48745657c2ea9a3a23b1bc9024}
\pessHexLine{abc6ee807d55037653eaf45544d7ca166ef2bad0a5ecf1842165cda2dfc37479ae6e1cbc338cac34969a56a632eb914bad1bd25bd9522bea5730e5ecdea21695348d48255d7c7279195f30f223e7cb62a11b59d3c4d09fe196a13fe816983ce43f9b0dfc09a874caa88361f48b56eb3c7e525b79051ba69169097dd176752aaccc9e8a8d2c19dc13f5499d6a707ab558643207adf6794ec1961ed0fe9b1f42fc}
\pessHexLine{39d7baa4074bdad2074bbabf58fc7e6510c835bbad5b59f91589d59f0b4bc14dbf80177aa89bd84f2de98651363b4a05c7e3861e7ef431b579e9f775bcff51ee28b83658fb1439e20d08bae175c0dd7ff38e918c2cc18dcc2ebb8ab0a65b2c068b4a76305139fc68063f82821fef3f6cf0f8124f9faa9af8d93bfa0eb80bc2cf45ab2af99930450c7e55d649471635f80780522630184c2ce925edbffd1e4ffb}
\pessHexLine{effe06c0782bca070e66f5e2d9f3c7d8d7bdadbdc7402ec45652c11bdf698719e2f2e50842848228776c7b2c6fac1b490b515f490a82d9920ffbed434f7dc8e6f2a45bd05ed30a7912cb4a67897c9de83c291138c4a5d14659b5557617ba777923529bf06788980584324f6db876289c02784875bd4dcac2d012a12ccc470e7dffed5fe02a7fe7106ef198f7e610c5317df5716c5136869ee479ec32622b5a25}
\pessHexLine{3628c7936c1803bafa5cbe90ada6000676656768b54640d78b85d86c5ab9f509758e28cfc3cd4ce2099f02b7a1fb73a2a7fc714b1357e97ddad0433a4a1c9f2ec1b88bc37b19c66ed5127a20329826cc2b83a9b894f5952d381e586ea40f9d03c83be813d377b7bc18cb84333e0c694a0e667eb0268293defe99a788682653954917c2525abad23ae3f5b7db19e7aab41094d1ccbb17c991a99c83e158081244}
\pessHexLine{e66a03e4f786021f075f06abf50317f84be875f835fdf7c7fffddd991cce0a0265406f7c5e7b5979e3057dffd33f4dd4ed7ffad798ada46b94cecaed1a65e80ca089e17b9f935a9551232cbcad8d9f18484890e5c743fc751fc49ea94a5689672b9a8d342db233b5eff9d6407211045d47ec53346a56946a632330d1c968a070aa395a893a4bd0ec74baee835ec868c04d459b8d5bcec7a6cd742d93aa2bdd62}
\pessHexLine{aeb47b6767f458a203484f906b5fa473eeb5dc781b28ac6faf11fa28f7552040c21bdbb59841136c043f20e35cd3632d977557c916ad86beac7cb97e3d966bb546263a19f40bb9762a941610a796e3c21ecc457f097b15ba93afaffd77efd8046e41b5ff2e6e9d0cfaf9b04fdb67f8c465ae1a3237c89cab17a3d5a4c2b8e2cf1c083fb9ae85ca428be4f2995461f00aed34e1cd7f9d6fde8c89a10d3b12f649}
\pessHexLine{383a36247857e7bacc264231649a52b17efcfc1faa39fb0b160f2fb4c13c9f470a12c8681c87bdc4b20c7022893e9a45e8b19ca09ff82a7d17bd4d04e79e9df469e76947fbb76f6709712298ce5db4d2be406e11d48197fddb7f50d77bb81cf58a87fbf5bf569a46c65917cff9edc8104c6d7689d798c2bb7d7e60db4463af34a3d39129f4f52f7996b7ba72c011d8f82b92a74be513ac25db763241d10f12e2}
\pessHexLine{1375149b67bc621c7355b01efbfc282a7e88750c70294edfee1df6b6aab6c85cc8a58a0afc0e8a49a4371612c9334e4b7798890a1315dba84011e18d49b2da8a32f145f5fe5e7320ebfd36d326be1b98df804db35cf5c7a53e3f57bd480fa2bcee33363895d718a417268c7fdbc39a6e833c34079b94bed36191eb762eb1a70cda858c118c448e0d90476fdff07761bfc7700c3bd297e0d6d34638284f82f433}
\pessHexLine{ba9228159c928b1ecf093bc0d6f341e7887c0db276cbee902bc987789945838cc1c926fa14077e96ab38d5558328e50385c5014f5dffe64504312aca68421e6a65d6974698ed10c9834cc2f2a23a8e31c883ddc161538f507cac0f3ed220e8fe2c2453939f9adf514a44b7c6b3e378b688fafac08a1c36b01f7d4c608d33e10e67f8818ef775e7818eeaa4747c514df512b0c1388070a1beba43c1f406327b2e}
\pessHexLine{418b3cc4c91ffc99e398b99d7a33670741de3bba6372f89021949eab1a5cfdfcef5f902df85478f11b4234c95e51affdf9e2394e0c52f0c5d4dfaefd7d9aac3be19bc27762dc37707dc60144beee70bdc650afe0e3b162b0c4f8e3002b75c6cf94a92bdcd6073afb29764b95d21f705b8d99ac57083e11ccbb18faa7bf4b32dcb82c08ac68afa44b95c3c3e97061a417cf747674ff38be45b0b9b8e91c5e1d66}
\pessHexLine{9e7852e9a4ddb0d5ee7c26ebecf4bf0ffe0f504b030414000000080000002100aa5c1393bd0400007b09000022000000486973746f726963616c2f5069766f74416363657373416d706c6966792e6c65616eb556dd6e1b4518bdf7537cdceda6f63649a3a2460da8a68972515a2ba984d428dd8e7767bd03bb3b9b99d9d80e42aaa042e112242e51914002249e8207e021fc249c6fc676d22612e28258917766}
\pessHexLine{bfff39e78c55dd6ae3e85059a78dca44958cd4b9768fb24c5a7b2ceab692a6d7bb3bf8808ed5cccd0785ee0c1546da921ae1d4b91cd86044a2c9499b5c35c2cc07b9ca9cd2fc48c23959b7ce92ed8a4265b2271c09cab4313273944bec2947930ef9127a5e4a42256dab9a0939691d290beb736954a1241274aeed1cb542998406777b8da8a56d452669b47f7c7cbdf65e4fb7b2219be12ba7a19a3c6ba51168}
\pessHexLine{d286178f6563e5502d1f1e5513b4efcafa487e2e7de9341270182ae3ca5cccc3ea5871abcba9f88c23a375913c5e77dbebb5469d0b27c995521b599391ad14eefe0e7d7948bbf47cdeca8dafe8e440350e8f74784a518bfd27624a87314513ad732c0f69f1ed0f84e06ddc23fc452536a3070f3edc5dbcf929be1bdddbded8dadcdc8a69f1ddafd426b5b096d835a6dd60bf1d0cef7983c5e5f774d1a728132d}
\pessHexLine{66113aa4d63bd0fd9d38994a35291d4556d7922e10638fc673c429c5b9a47293d72147dae8a691138a8aaea10bdafb88fefad347b9e032cd944ebc55a67940b56cdc294e1f11d6b15a3dc5e0389e9ea6954cc357e1165fbf0e6628dd967a4a5b836b5df926b606b7f53f9e53c588c3d1c5e8659dc8f0bc6e75895fe22c7c404cc7774a8d3675da74f5b2078c7d2cc6aa022554f6896e9cd155b244716abb3ae5}
\pessHexLine{39f5c330d342a8aa33f214beab42e824f49938231a8b5a4e99408380edae66446b009a1182b5076bd15557b02f031725cc0a9e5fad410314ed8c12954d7afb222be1d8327101ed603e07a31a2714128a8644e63a51799a0080ae330d0cd1e92b5138c0d803f89527d00aa6b61655952ed998b241205c34451996118a34b478f323407a86a57f3a792a5f48a3e90c28ce694ac3e58b2566d9ee8c1ed2f64b44b9}
\pessHexLine{7347db38a96433e1a38a4ab6ddc4cbe1cafa8077c65e3ef6673c148a20332aefe4671e9f589fedee9dc5b40a16d0bff61f1ec07fe8f7b637fe539c6504fd0517202ad164327fceda83def33d605e72c1cccb1cd1a776d545701b611f74b6d2ad86020740059ac1e466242e2e5f836f8bcb4b1af541a59151b58cd76887fcbe6fb2ec629d2ac94aadada49c0b39e2c93dbce55d885877150704d83737a2519209}
\pessHexLine{93dfb969ccb101c6c4aa0b190639dd08c62b0da9d0d03e33e4a9d7f96306c8fe4c661d4b5d12543f28411a2640ef9d32ebc376288afefd2c87540ed7793dd43977ad66380bbf5aa77ad67a7d8e5e7c0a69400ca43950c6bac706223aa268873b9f22e47e12ae8b55092100cc0b36f7a7f0c4bbe090d65eeb1a8214ef117bb1fcfefd0ba5fa66fafeadc99165997571f90dcde67dbac63c0a9c62c6f8dc65b28d}
\pessHexLine{ff2dda23afc0b3399c7ea37351a97cc40c0ee6ab0972cbb3f9bacc23aef11d650fc35baa7bc0c4cdfba0ecd3d1bbc25f32a190376228def61abe3f83b2b899fedfd6ae2ea0dce2c225dd54bc30d0a646d2e2edefeb2b35c5277a57b9daaba8671434093a04b5617d618d00cb41655f5ce01ef8c49489fb1fa78bb77f209162c5c7919760fe05e40d5be379caf26a049563916343ce20b16b8bd5d59a2e55d917}
\pessHexLine{86fa4a6f1ef77a12bf8d6efc40f907504b030414000000080000002100af133abbf2040000900c00001f000000486973746f726963616c2f5069766f74416363657373436f73742e6c65616eb556cd6edc3610beeb29a63769bd2bc74e8000061c20761df4d026465ca0408d85c29566574c24522529ff24e82d28d2630bf40df20ebdf751fc249da124ee9fd74d0bd4c09a22391c0e67beef2365dd68e3e01b}
\pessHexLine{699d363217557a2eafb47b9ee768ed0b51cbea368af6275fc10ba9a4431079ae5be5a45ac05c1b7025028a05d297985508465f5b10aa00bc42730b46a877e08ca08e1555a4e7dd821b913b90ca212d9c386116e8a090b9935a09739bc277a2815cd78d30d26ad539a48ea55df7c9959c53a06ccc0e051498eb020bb8d6a60061102c92b1a0606940b247d00d1abfc2a630d98f94a8d1362247383fbbb8583d71}
\pessHexLine{44960a6c4e4d012772f1ca2fd4a69f38d5c6a08fb3335f1978cd473ded73f3bc75baa6752a8c9c290a92b3360c7c2d17d2d9282a70becc107ca8e108ee3efef1335cbec41fd168a8a710cf68f0dcf0a9b038910aea0462d3192670741c01c483db536d5dda2a4efc0fd295dc0587a6a63c54e448df5c386c2cccd2c2ef9fd097afd92cb554080726490fbba07c9db138536d8d3e9b5f1e5b4ef55b8d4eced9bf}
\pessHexLine{7c8f77bf7ee639028182bb4fbf81a1ff9f185a165d4a312fb0371cafe46446665859844751442bb5c11a70882a0b7616623ac7117c4b50eef68e431443c071ad8bb66a2d5c4ea149a6141aa5ee2d59510834b01eb99fddca42dc305ae8a41668bb06de26c08be864dc8ee2a7a36b9b56a816aedc7bcce787d92d792aacac1bd0aaba85cb4d9f1c876d2ae9a8fdeb4f5078e3a084e3675d00a2cafd0740e677e1}
\pessHexLine{bc65db79db8eab4fe4ae88ba3fd1341452efc9b6755661464d98279652de0c6461840f22fa9370ae7bd79992d5f8a57069dd56d97b4ab6eff047268a621cca340e7166f853e84ca16576874da82c2c00b2c2223368756b886e5c353e1b41141e51ddd22b511ddd7dfc9c8009193aa69f3fa18f732d717e6288908ec98d918bd2d14cd9a5be53a61038095ac6ea3781ef49b672e212a982e8b82d2862f472e6ae}
\pessHexLine{35d8763e97379d085ab025b38172076f66adac8a37299c685746bed3c9995fa81dc19b14151b723cc92b418ab22e99d60bda8c00430ae7b56b6040480f79cb021d0a4f02bdc50352c71ed73e255b7cf0699deee2097c7003f563271aec0943ee7ff97da04e47970a19ba94e700b9305cf1f0e1a8dcd36b53b1979fb893a350612ef1dec65c77b07e2e2025663ec8f13f13b58b5c26493f734aac2d39313442f0}
\pessHexLine{e81dc6074f46e5a8d97b42bf32e11868a01ac571b977908c9a842696df55b212881badbb6529d82101d429a9c07477d1dc83403f184c67bb4c87ac78d31591e92b38dea46860a4569e02e381af53100e443448029380cc9828d440bcd11730632805755ad12639c0630c2123010e43663624a9cfe2960e413c6f154826f6b3fb457fadb69025d17d3a40c0ee794f14d3f97479910c4f04ca684edff75e224bf2}
\pessHexLine{3c78917c314906c8c6f8afc0ba96436241d75905ef0a04d78c0304ff53b978f58ec264eb85a16750c697619ade5f864e4b5f29d2d2925f7d414ce9a1b4bcefe9c945f398bfe3f9a220a8db315452a1302ca9ac9cb4df0c0d3fff50758fbf192944ea65da8b25949a95965ea10aaef9b5c1b24a4c3140ee64d16227acadb2adf4a2bda6ad2ba010c5126cffb3b676d8d8059dd87a33baece250317e06f275b1f6}
\pessHexLine{62590937f617ce20113e50769fa47978b692dfc90036be4f0971dee512544f47f1e10a5d837a277b8ffbb7e743aa7448bb6e6ee1778822a4326dbdbfff06504b030414000000080000002100b6c15854af0c0000ce20000020000000486973746f726963616c2f5069766f7441636365737345786163742e6c65616ebd5a5f8fe4c4117ff7a7e83cad1d794d769fa2e386cb71dce950805b712848590da6c7ee}
\pessHexLine{597bd7631bb73deb19408a4484e02d4a42f2080f48904f903c27df643f497e55dd6d7b6676f7882221386ebabbbabaebdfafaacbe4abba6a5af13cd76dd5e4892ca2b37c5db58f934469ed79af1dff42bc5db6ea4235c7ad6c2e542b1a95546bd56cc4b2a956428aba51b56c542a747e51e2afa46a40d2e6552964990ae9e97cab8e1359d72a0d45d5a47929b17b210b59262a3d6e1ba5444d878a34e77d588e}
\pessHexLine{c4f16b5e29574ad73251e2ece9cb97bb17ab6a558ab706fa0fc1578b27c3d1866c32f1be2caf26f48fd3b4218271e60909252f94e14c079e3555b58cacf49399718f3893b56adecc9b364ba51df12ddf910b55d0f15dd9e6e5c5d332a920f685e7c9c5a2516bf1aed457e2c14cbc03b58b37abaa982e9cc9bca14526facfdff96fcfd36dd3256dd728f1b49749fb7699aa5e5c67aa519e10aa6c9b5c69f140bc}
\pessHexLine{6cd3e80368f45d5993e1cc6610c8a6d860f945cd8671c790818f41a7157ca0cd9490d05bddc28a6c102d2a9828128f8586d161cc5a4267a42810575a39aa54b5d0b2f6249ca35692f6e7566d576a23d6b964e61af6142b5987584d8a8e34421294bc889db00804916dbe56de15ae21161b50d2dde8ceb966ba42426555a94492a9e44aa5ec29a95a829234e25f931658af377ffc26107e3f8c49e8008389fe1e}
\pessHexLine{cca09b024e4dd784ca599edfe2f7b5b60b2d4defdeed03b92814efe889eae6db1fdbb0d7d112177859add423e12fbb52f462f686f0db73a69b3f0aa205d6cdd28696f2a5e8671b12a91425c90387818ac000770e374110dc7cfb0fcfab9b7c0d85125dd5a8d5de55625dab44f87c7be32f375ffe19827f7f8be0fe1a635e7a805b0be1df7cf507d187c2bf5bbae07c3d7f2466e6563df3c67fbffa0a4bf8eb07}
\pessHexLine{43355b0734303cc1f48b81269c1060abffaa938228d7a4c18074bed8802354d61928c189d7799b61ee3351e6056950e7ab5a9cdfc273ce5470588dab60639e819cefd75cdfba219c444d048c7b5aa8d5a3d8b8de9c372e36712235222c232d5ab178e5dfffb417c9d6733791c9b5125902caa45a11381a13f581588b9bafbf1391fac488c85ba5e834854266180ac3af2a11b0e75912de7cf917a06b97a8b75b}
\pessHexLine{35b7148d82b729723de34f19bb148664ef68a55631491f57cb18bfa1043fcfa213a60ba293703a3a8597858f62f235cb1a91db54c46b1366f8578d4b8070dc099b4fed84a24832a4fecec9110420ee507455c04d0bb56c850f792df76659bc6e7743a1990aec399e7373c6ab58033fd35787f4a7bd737fc2b4cf8d276698f20d26603f3c2c3218e8bc79e3e2a0df401913a7c6f8746f7cc256b30b3f4c51c2ac}
\pessHexLine{cef6a74e0db210247c98b725320dddccc933210ee8946c2237e9242eaaeaaaab5f2db85f564f2db0df2e2a014b60f4d15915615746bf3b2b6370b8d92493f3a94cdd8803dd109d0c9c87b0592d5a9997e416dd5198912c302d9199e463833cce97cb58f51086bcc5a2c76de876452af2af441704a47f700db32e8407816bb0735c46e7297bd82b799d88ee48f0f5c0842396a25274334c3b094de05750881419}
\pessHexLine{8f99f01911ec1b97421d1a51e610e83823fe70ee486f562bde9c64b2bc50fb3bcd06632c215b618dea0d50706e67e6b4facc737187ebdefced5f56044e815481bd5832cc7fc390fb121380c2134287a82e3a8dc1290f5679c9a398475bd5549ef79b733a6e3ee41ac30e82a500b02d151798207fb1e7f8f4f7135add06b3ad453403935bf1f0f53728cc5d85d1aa06e6680dac713160aac59aa0ac1712c95d35}
\pessHexLine{5c53a5f945de2277144aae09166539148ddec2d48eba5b625324deaaae4bd4454aae046a927c89fad5d49d85ae4c7da0c1a6bc6833cdb5a8ee5643b9d095a82caf0c4eec47178f1f08168d03d9c762d4ca2ba07a10a182b11a08693a6daada4d2ff2f6c53218c3d91c122baaff20ece4b0ade58f9fb82106dbe82432779d650e9aec1d33e13b0ea0c29fd300eeb21dbcd4a41bbabd4f5cdcfd98fdc0739270c4}
\pessHexLine{3926299598813925b447840ce4242ba3365c589b2992736f0a27c554cf3deb4aced211c5400cedce8d3fda128d81acdac332edaa11568503efe0b046351640b934d1d0b5b6bf188fa110b750ed2c2cbba2f89d2c3a25cc05acf666da945d0c675b537851f01d565b56804922ba4f8c7e2ac898859c16cc6e8a0d97838614749764fd4f950c1c88189239a7e8ca6555a4c3e1400e02305d1779eb06a8544ad5e3}
\pessHexLine{379e168a70c0e08a6f719aee18e5e5259cdb000d917963c5c35c86f09ebc104dfa8ac47bd5f431d8e0058630443184c20a604caf84a1fa4f50d66b8f4afcaa42890f3691788185e63a877146d0e85082e4d848cc38a4b972e66b93dbdbc48943bc4ed3dbe0037e59e8ae68e9fd604082b4718194a1db5d9eeec962a41880e2938e1ebb9fae4ce87e2ecedf53bf075c8ad5fc568768b9aa9dbe3230b9c0c4997d}
\pessHexLine{27bf8964b5b2ee8157b1c8074c187ce98e18f011048b889ed3a847be17b4997c217f6827d9a9d38a59536e36488a44f027bcd028b8dd15c442e40315e388459ad1fbccde81a8632e2cdb501fe8e3a482d836b4e68f06e29e89a1f6164184ad083b537d2bbc5f4b7ade1084511e7391e75e477ba1324152b6828dc39fd5169f4ea3fa7313d1c625cc81e68c8530dbf5cf12db63c9138771986d77eb2b5265ac3e}
\pessHexLine{89b5adb2b8181faa865d48739814c368d9f610008dda3360c6ffa374a3e043c51ba5732c1fe81d056b2f3663d13a244c0bacb4f3810d0744038654d99201899f0d09470cf7c7c2411010e5cc3cb9f7132c31dbeea6e5c17c8e2ba10d48ee8f8aa16c268e0d5d6f1a1733e72c7eb6e1d34e671bc7be3785417f783e519bc5cd810bd1e25a16583bf023b19969e79677b9301b63f062ee44eca714deea99c774de}
\pessHexLine{2a72357edf51050e166196d39b92744e3586ad797dff1e35f907f073680fd74231caa167afe40e8b53a7fc495ca2930917cba73fe26e8291f728fc496cf027b80bb4a0bcd8aa67affe8bf14fb6356fa2701aad74789835877387449bb170b30787ec2921bb4448b69f9bacfcb8a5da79e8e815d4930c85ca29ad9a95b683a3d4945faa25105fb739ea386ed31da354168ba24aaebc15e20fef1954e8b240a99d}
\pessHexLine{6ec442c1f796841fd4cf85e617f47bb7f5cb7e6400dff4ed60f81c69b96a90584a1c9b9775c79508a528d4f143daa5946ddac194df272cc93d5b585be3bc36a3046f1833ac7d4ce1fe319e560a1e0a694c4b91eb0cbcfecc7552d94a31f45139c13b9c735a8a6d09740baeeda0111e2ee2da8216fb9203457f55a51d3db4c0a10ee687f3e7739a77217e777cdf19dc047bbf7ac8689712a801fc0e90e97da211}
\pessHexLine{0f07de519255d4af4db1eb126bcf00bfb523a6894bee06182d301a502f40c0b9d36a45a966521888e96dc6200ec6903a809d00daca4861fee947e92f4f3f1a393838a2b281f3db2dbb0702f68a2784fb33f1eb5f5e83d178add7c62b0ec20e1b6d4a9a89a1cf8190ee56aaa15467da314848c666e232180e0a060e0b06415604ddaa26d5e8e3cb08d1361225e3d50e04752dd72f845c842e65d0a3de6400b9e0}
\pessHexLine{d42f1777550b5839bd75c5f5e6b0f3e6ebef88eca047456b7b3d2aa2a3b6ed8fce6ad31b71238298d07573b811a1fa7d45cf6cd2b61eb2453ab431bd413d67ff83e9b892649fb8d756c4d5bbcbccbd6be3dfe35bfc7aaeb88fe5fbd4c09c444114055c3d5d02f1b98865e233537b0c977177d929cdcf264d244a054c1c330593231e2e0d0c98b6aaff9e6ca18538cdd7dc1a5b7505d22a63043fbedea7ac3370}
\pessHexLine{338ff4ea19f5a8db38914d4acdde121853036a08b1ed200e4233340ae6161277bc84ed3d9b3eb3f30de492902e42a7e331bf22243cc090b96d588f9d33a86d81a43269328e0d463c06fe2abafb7cf7acc957eab9d419f58bf3b453fcf90c3a622d4127cdb2d8e99aa2989a5d4ef43b6998f73a1c7c04954938f80e2975d4bcb150179229437ad7c648365cae982ebf1aeb3a6ea50edf1e5cb4da0f0a54f88c7d}
\pessHexLine{416eb24c5bd7ec82e0e6ed74cb81009028646f23b5c5c6c9a83639399c3d35f3f4e3d4f4e23f33ad42f74d23bfc8cc1d269d50128bfba4a836b6618e9a8c0bb2306be54598e9d0564d47a81a8ecceb61f8b2c05f7749f458da8fa443b40893f6e092c84f502312d0258263a200ea9dde66ecd15696f2f9e021a6bee8a76047a508ceeb66e9ce6792735dd3f74ee77e59b7f319c204af7176b2b58ddde7a4be16}
\pessHexLine{f91f76e82737b5ad0232d8b4e7ee2c86cb0d96e88851337498a142db7a76bcccf7b7ddca7f0f706dd7dca2e2b9f5522cce5f17057535e160ee9b8f9e4fefb9df1d9c2ad5a1378b5ecb967aa8da493e7e927140c1b3ee27ed682afabec67eb6a5da38185eeaeefb12392ab98f51212112fbd6f8c5c8a0d7f84e9c2608aa77e94d6c9e725bde2af046e3f7184b16bbe7d0115ceac87a16b58d1dd0916ee793f0b1}
\pessHexLine{76f33c85f03af8df02fe0b504b0304140000000800000021009e568d29a8090000c01b000021000000486973746f726963616c2f5069766f7441636365737346616d696c792e6c65616ec5594b8fdcc611becfafa89c426eb894769143b4d05a90e45d44886c0d2423012cac891eb267d916c9a6c8e6cecec80202d808a46b8020a7c0390888f30b724ffec9fe92d483af79ac5eb613cbd0ccf4a3babaeaabaf}
\pessHexLine{aa5a262f6de5e0b7a676b632b1cac2a9b9b0ee6e1cebba3eb954b19b98ad25f74ce5d2442d1f6ba70b676c3199dcd8ff053c2a3494958e6d5e364e273037973ad9cfd44c6790989816aa6a19807135d82a31f40b1715c669504952e189ba0e26aa4880a45c689c560e14e45ad54d85124de1f4b9aec0a9ea5cbb10f66f4c0a95ebba54b186e9c9932763ed27b6d405dcb7150aa3b3657434f05815cfe0d35eb1}
\pessHexLine{3fa04ef5e8f77dd2409da36055eaaabb7327b5c18b17e7771b6773e5ec307252c416af76ceea4c2b6be7e18356eb616438643249f41c4ad2fabe2ac14b2181051cc1d5777ff1e1e8187eb3b7d83bfc2a851b9086716a6dad21e12d717f0dde9780dddae71d7e95e066eb4f26b5ab9ad8a10de154e5265b825742de2d5fa4bad213803ab3e89923b85b550a579c9a024af8cf5f8161f0a048f4a58fab868379ff}
\pessHexLine{1bb8fad39f615ae952a187eee19e9cd0b00f5fa41adcc2825674774532d1ed73a89b3902032abba87154c3ac3199035bc43a841315a750eb0ce5a3b7d92a933853e835532326be96715b812e9a1c9d43bf667a6e51cc1aa85a9cec3fd34b7095d6b49dcf0927a41622adc9c85990e8d2d6c6d1bcc10ba26b134434a9a90ac466c3267bde1012479823fb93b8043cbc84259b3dc4e8106ba265472e7cfab9fe52}
\pessHexLine{5716bcdc264dd6d4801b4aff6c7bfce9198da37d015e38d9fd123c87d0c31fe40ac78666a7f834247e2c3724a3ef5146a61de4cf3816c8238887b2fd2ecbda253122a79b23142dea30d3c5b96310b66b5a501c0b2a423b3f2dc09b37051838fea455d00464bc4b12edf59e41c5060dda75be4f67fabedf0a4f587262cec97b62ca4eb7162638ed315492da0f0f70eeeafb1f58a58074a84907c10bc96af7789e}
\pessHexLine{f88a2426500b4cc9665f7e66930d7bf957dfff536250ab0aedf9a28f0bb4fee9d8ce3949785432f03f53f5b3a9329558fb34648d4267090521325af2c4e6fa8ed809b5272df1233c0cf9105f0eacb44ad6ceeb30919f6d1fbd0b68ec3efeceb0f1fa9b7accb91cb15011c975bcf056fd9f0ebbceee8433bcc5da05240a440dbe0c2a198ec8c0abf769f820bc5099f859ceaef1ba2ed518a3395f39aa91297fae}
\pessHexLine{8b9b64fdc62f56f8adbbed4ba2d723b1fb697b131285b1df6d3b861a3d072bb4158b5ee17d24248e87e0b87af50f9c38ec26ecdac4bcc9b2dfabacd1ed012881161f33d2674b946a674e61482090a3200ad20a114873e21ab67ba49f47a44764e6f3302f21c55d9a48589cd05a50e447f867b035a4d5a6b5d1b5ff379af24c37da7a6dec9bc16d626bf68b27bcda7201ab48c2fd757711c65a87f1565843a7b7}
\pessHexLine{938dd61970c448de6efe139692ff3cf4ca4827847ab77d0bedbd9b6bac9be0295d2ae03b052634f54317a0a8b3c1474c08e2a4179b4e7a4941c216d80c940f71d3fb398702c3130abcce053e4647610bddf9eb2733b3b0622bbdb79f2a4b1c5c67540a0c5ad407c6db13d0c7b93c4e5581555f2739f231ae5f8137ca7f91df723daeae16f054a66428a215677dc0b2feb9ce791855ae28ee4d50cd334e3ceb30}
\pessHexLine{402c99e47f8f8394d8f4e66dfcfa42cdb6f9f2eda8e82853cd3a5ca8d975a4893387d7ce1c5cbdfe3b2de0dfec9fdf698e689a3bde1838dcc1a6987d904d83346d09954daf2ff1ef1aad1fad8188554e0767538ebbd6cbd48420af5ee7eb7e7a50c504a91e6b3102802cad9b19cac553f17baa2e5017268e960d3a7a8f204dbb059461bb64463ea3ef2bd6f94701bef51965ba76f878b4e448e8d51b828a224f}
\pessHexLine{84a7837c5474e5f3ddf0e390cb34413f9a02f5c66bd4e141d07dc305017f1c7208a8d9acd217f02457597657ba40140c9b0d8dc016bb11fae2ad773fbc765466b4cd6414534fb62d8c44b865a9c3585548e66b27b76b09d60ef6c05beba3fc1e75723d6f2c084f2bce2b2c994c814d5e825327cf1b73d11a78d72170f5fa5bb98edbdb7923e2468769a5de38098f40744a9b757221cd093a02152000525fa30a}
\pessHexLine{50d8ee964ecd320dd2829795bd3089c6f88185ad9ed13269be27adbd08c868429a4d7e8971be28daa62780a6c878010845c536cb4c4d551f364e2aa324b7047a1ed00937484305c26d7c648b8835dc55875cc27280f5b82861bb7d20d3bd475122884eb1b580cb2d32a2c82275965bc5dd1a4f7a69825f93abd76f869daddcc7b4066ef7b2fbae1d77894b48c157df626611af190ee291b7f08697d8e4b79547}
\pessHexLine{6273c5c5c710b6639d625b3b21659faaf5f5da134deb4ba42ea00371bfb70b7d6ab64e19d83b095eae450aaf8236159c1e4b91dc16c2efae90d7267abe21c25fede0fbd506dde31a4ac13f0c9a2834e17640f5872c82f51a7f3bb686a55d8db7db764ada19fc3ca44fb9b777192c47549070a1678b8c7ec4aac6004bf5bbd3e6c238e2f66fda86833a2c21954755688a8ca873456542302e0d1830e84ece2ebc}
\pessHexLine{9b4ba6e34ff8166bf9c7b4f94780c5f39268321be38dfa198ddd069fdb5f1b9524c060846028d0610920aa7bae4fcd485831ca5a54c3b6884e053683693847f2c952eab776125dc814d20ea52a8848ef6fe4e7d7418aff1b279705f8f7bfe45822ba8a40e049c5b8d9d6f6454944eaa545582ff3bc65d254b51e1715445427bdd2c8885a5cc0959a6702fc9bf4401dfce04ed4a922c540df619db583624a5459}
\pessHexLine{c8f99ec59b11a5e231f204476ad203a7e3672804293d8169f46ec38f5998f8e979532689b24daef94114052486df0c33a1f37d3675a61621bfb421b9cfd4cc64c62db972367837478f6f712aefb0dc988229cac6ad5174bfb176268efa77d77732f5064f7f14a15aea05672a5345ac932fb43059722c4dc6f51c3b1556afb5eb9a57dc909778f3e919a6908a09f68f086222d669006538253b768f0529bd666f}
\pessHexLine{2ec15cfc060ef776b1b650faeded2991973719893bb879f3e69e37e504fdabadb57b7887bac9c3daacf06a74d6624fd6f6ddd4ad5bb78eaebefb9b7f03251df0122c25aadab1ee0fd502a6e82bf07e4de7606910e6f42cca0f34ab8e0084ccf94d6f25cc350c3f401d77e6525a8d18ff5c6199da641136572b5e345b0286d0b9f2d9a4114b44b094ba724b3f6c970de170cd119c96df7244a263ac49deff8ceb}
\pessHexLine{521526898ec93943cc36921536365d9ff181bd49ff08f0c13dca90b5aecb5b9d377f74fafa8804e66f74da82366480f6df7422e496b5a4c02901439671285184a141f06fabd45ed4a71a83f36e766e2b64f6fc89ca918f8a73466c94dbc2e2422c6711012bec18263b514b43d1cf08d9ebe4ff6478954cb059000ff6ec61db26da5d024b5c2bd917cd34d19806b6fe8debbf504b030414000000080000002100}
\pessHexLine{06b1b883bf050000ea0d000020000000486973746f726963616c2f5069766f744163636573734c696674732e6c65616e9557dd8edb4414becf531c2eaadabba9f7a748a8a18b04858a8a5245b4028955144decc97a5adb638fed64b3e202092eb60f0077a85c5402de80e7d927e13b336367936cbbe56a9d39ffe77cdf99599597da34f4b5aa1b6d542cb268ac16baf93c8e655d8f853283c1c1bd8fe8452a29}
\pessHexLine{97a26e8d4c28d7499b09438d3067b2a1581b23eb5217494d8d26417355a846923c2f3315ab863238273d1fa8a29167d250dde675444f9a9a32599c3529a99a4403b7506b10a868f319d4f49c96529da5d02bb3b6265d485aa6b2601df82adba697a76221692621437e6ddce5a8a98ae8dec1a010391214b1a4f157cf9f5faf70a04b187da9e246e94298d50fdaa00ad61a1bade7d1139ff2fa64ad4b63514af3}
\pessHexLine{85324d9a88d56090c83915a2f946ae285822dd9a46f4944bbffaf5b79002819fdf8afa153735c4374e697442b5cc64dcc8e4799b13ac447444fb1b879a0f8f070354ad8dcc095dfcd010f336cb58d7a90a3aa1c027d89d701a6f43ce63b61a10d52a2fe9d49b0df9eff7226be5d0594d5c8d999aa3e54145069f39e63b72e1fb54dec21f9c05fc3332a238931458cdfda3308c725152306f0b7a49279f511098}
\pessHexLine{fd6aefe5883d8c3897705d692ef3a90f766bb1361d97084223780a04e060abde3b54a10bdc1cabb5dda0abcb4b5f1ebb0b10360258f7b5fd131e54eb4e59c4a599dc0d71f5fa2d393b0cd259b2d533d1442249a6999ce20f05d7468c339ad234bcf1b08f95765e12b5602ffcc730fc29884727480dd940d92ce9d44164825fa22cb395ed5ac4dd44efa3bc3410c87311a3936ffedeccfea01af6ca7672ac4ec1}
\pessHexLine{6c453a9767221cdae2bdf9142d9ec6021371ddbefafd5f0a38433ee75a91e236e242aac2f0eacd3feb2973bfa77e11dc34e7f56011a6c2e7e1c3cacfb8233bc4973fd3c28e6f59ef635e43fc7a485537e7e0bd430d231fde8fcefd6205ff75b439f6996e8b04612d04af659a6e242290c343ce00f4650cb073e13dee55bd4702a15105ef148067a99ad41efe4485ca98204c497f12eb8201765e934a21b2a71d}
\pessHexLine{3a5a769842cab3629b7043dcb01856967817945eb0eb145f9d3a9da61793b033b227ba00744e2d1c90ff94a33b70b81adc4107ebbccdec3796347f4fbc238b9a1ec2ae8fbe7b18b5cd6641e982b3e986b9f08b832108f8ca8239336f40867411aee9707cdd97fe705f8e325bceee634a1bb0b0d30a6ec042d88dce12ed5af5934fb78abd9daff73d5d2d65dacc6ac4a28865c6f95513be14d3d4af6541a716c4}
\pessHexLine{136a6b559c6ded13ef19418fdc92c68dac9256327d3af22cfa6def77342dee04955dba6b3696b884a7b2ba95895bdb37ddd98377aa937ecd76c9543ca58d8d1bf29d64461b97d0e6066b8bb9ce92cec56067f5a4d7ee0bf72e99824405eef6a991b15e48f3aebb72b6590210493b9788b0f43df2c33fe901c1258bbb5678dc09d718f1c61c60f60ee3d95d2bbcc118c282af1571f5facf59e7ca88773418a2d9}
\pessHexLine{b6686645ce52bfe238226358252f24ca874e725280a76cccbb3301d6975bb98f71fe5815b5f4ed3a7d0683bc6cf0e89950501abfe94abbe9c6432aa3b151b9f4d675ca6fca6d15cba9e3bd3e5414a75ad792124ee43bbbd86f90398fa0073b3c3a3c3cdc0bc6512c4cb2bfabbce7381cd5ea02d5d96dbee794fb8be0c1834f80b63fc203b83a722c9f2b533736fda7624963e20bef630eb4b4af95baeeb666bf}
\pessHexLine{7233b4a564bc5e60ba0b91ad8f9f20c967f2476934058ff85d6c17bb7b6b46169f78c86202a5853baedf8efb589b17d6aabf6a6d9ba7364469f04c35cd2a8cbc1a5fa0ff2fe6e9e4fd311319ab447e78507a6cf9daaa2cf1a82b89197481a7aa53babafc85ce5743fe6f20618ac1c22976cdc51eecb37d24d8bc27012dbb9be8d6bb9b5f017ebbf032a9d13c8445f4bf0893512eb40f7c4df37c15ba576ab3d4}
\pessHexLine{bb0ba37bcbcd6c4dd8024c76f09969cbec04ab401d0b158775e0d742142f360fd8feeddaf9e202c0e3705736f3b28eed41b7849d9885c29a460dde64a863573eb3e651bdca732c73dc73bbffe9fc07504b03041400000008000000210073554cd0e10a00008a1e00001f000000486973746f726963616c2f5069766f74416363657373506169722e6c65616ebd59dd6edcc615bedfa738bd126953b4a50628ac}
\pessHexLine{5829a4d882833a89601b8d53412086cb59913297a439a476578e81022d02e7ae28fa7355a417061a3f417bdddee721f424fdcefc70b92bcab2dbc012a42567ce9c9939f39d73be339b4dabb26ee841a69ab2cec6220f0fb3b3b2d91b8fa55207629ae58bd1e8d6e6cfe8202b92ac38a1b86c52ca8aaa6d148949236b52625ae5dc25682a856a6b995023ea13d984b497e7106ee409e4f26cd2a8d15814144b52}
\pessHexLine{f82c20d82a1ed9a492d5489a64733426d9b8c9ca42d48b909ea0ab9995342ecf642d4e24c93359404f212158940d2bc3d26425f1afc0949bb7460554a94a8c251dde7ffcb8bfa3510939fab4ac6ba9a730ad74af9bf0abb24e141d8a4ad6fb59dda48958d03d5928b99f15a35122273469f3fc577241de4c51a968871ec27674f1fb3ffbe4cdf1fab950cf0e4556fbb4b3ab857f2df25692919e875bf8db369a}
\pessHexLine{6082244b442315bda8688ab1d0f2928ebe90bf917549d363f20ed0684e8120e10f4c3a22fc780d94554601848cf57b62af7df7ec5687c561a4150c27b9683e87026fd216a468f713f2583aac45018b37be133093b150b62e84f92196e54044a7e994856a29123ab0fbe7552a0c3ef57d7f34c2b197b59c2e0d116593c907b0c5fa39e97173ba78f5aa7f266ecd469fd373f1ed9f20f83bec82c56d6ba09b32ba}
\pessHexLine{4b8d793cc52346055a335d6103da255502f473464abc80accaa6151d2dd71068034fe534b207d06b70a63e1e8daa3a3b8338397bb27014976d91d08ba7f43536fb6451c997d8776787a7b0c2042f4fb1a13f9aa6afd1d45abb194ba62c71f1eab7340f587aee87b92c4ee0ff17dfbda69631058d1d78262bdde8306f37da6e7bf0d3563b1a7a69963529dabea122cb1927bc77fd3e2e0b841642e048d1ae57c2}
\pessHexLine{7d0260104d2892249ab679e09ec7e514e03061c4b5e532c2875ebff0a16608696398a7f9107e6704afc3d58aed9c5b5a037acd0df6aece8ca2aab0aee5216bcb3658b91a39539505248e34588c92487ba933540f20ab8efe533a383f0feab32bea74e1bc280cfdb0c1448abc78a137c10182a324a78dfba2c67ebcf5702be2553f5e46b7fffc752dd279100eb78cfbd412f96acc0e533a1bd344e44afa014b6d}
\pessHexLine{5f27e57346dcd49949ea85553c8d4e6f38a0f59426a755b3a012f9324bd0d4c68a13e3978591002e4631f63d4e39b1d50b58b3696bce8c1d622815f0879ccdcc532985ce0c53d9bcba69d042e3548e9fe9f4a7b3147c4deffe0344d3aac4234bbcd6c1c4a69b2f2bede9ded099f8ee508cfd0efc70ca905a1e75a97c3f2cebfb30b7814fe442016fecabac2990b6b556dd3b6770e965782e3ddb7c0b185eef7b}
\pessHexLine{16696722cf8cd18672fbd02e3d7df2c3b8631b1cd66565b6ca82e1167e0d9276671da62e5efdc3f56ebbdeb2dfeb466fbf75f4f615a3adee8beffe6ec49cc6016319497ff7cabeed5ecee68648991cb36ead978cba8466d4ac23cf9b96499bb78ab556fef1e5f6a3636eb7d0030b639466f0156d737e421cf45206e4edbb953edbf707a7d6fe62beb8e2e05edae487eece8bbcb8cdf2c4d9c2ec0dabf3072902}
\pessHexLine{4fb96b32fbc2258025b6ac0e5e162fc1c6f41c1e7ca0df062782c458280038658b58af59a6503d19a2a1f591326e044c75f1fd0fe956906e076911a46717dfbf61fd7a6ca497a335138c994a3d2c156778d576e97ba256dcad7525c11c04ce42412a03e3f1ecca112fc8bd1b37364d960fd91e6e0ab3e2f4fe7397985293ee1124d93a23c39d3087b49bb1f3d351b7c063dee05033c705f99c03438a28045271}
\pessHexLine{52efd527ec924938817af9dc0f7e19c12a7a1693533b293e1edd2ee762dc2cdb75b411164f502d6e7a5c62406939093f330139543247752193c7ed94cde75d934e7618933ea567860d95d8ac3d477320ca02f1a78e7a1dfd5ca2907fc6a94ef76bb139eac271e4a04da2b1e7d511b454ae1e640f88f3205d30109fc98545e2da9e6c3089f09baab5d12a88820c7fa7f84b533bde5b2d1b98410002e97c7dec06}
\pessHexLine{0fe67fa71b7af8c6dbc72f065d28b283380bdb955ee6f3e9a55dff3c483fba76ec06651b74ba81e11b3dcc2dbd572be94c67c8c71eb505a75743e2ca62c9371a11834fe562164051554bcd17928c0b5e1c27c752594f31f984878cb8b49e0210592172f89d29874f5a014ad248a9349f70219f0947ad4ce1ecca8b1fdfd8eae206823ce2738347faf10d0806c7e58762861780718ff6f10a618ec19c155d5cac}
\pessHexLine{802eccb877d33eec6f6e690a6c5f35ce678cf33d7c703adba7d992098f7308f1adc5c8390b47ed4b3aafd70851180b5b5bb20ddaf27b7ed116931271191b326af801b66dea8c3ddd04aa191d5d7cfb0772aab80609d61b8e7bd1a66b9f9645a9db0d8d9fe9e77811d990bf853df162ef7efc49af751badfbb6d5043f0d179e8057d229e772aa39d6cecaf0cc71d235e70d7315b28c5ecb3b1083301c66d6c8cd}
\pessHexLine{9c53a9a59820a88ae3363d11cf906f883d1d890be8d35270270dc38c2f623290de49598f0c98553b45915cd6ba1f255b8561d28c0210576e88b49a5aba4a511383929e6b65bd1b26dd2eeaeea689d9384876d53694b10ec2b42d30ad6931e43581e9a319c88f6626fc44708e52b3ef21e22768b5ccf03829af94c99c10c4003b63aa223674e76572e606b3f2f88ac1f186ee1c188cce82a98000b18badaaf219}
\pessHexLine{4b8b1cd5844c9e009c1c64925dce282c9fa0378127ccd65670683816ca12b3e1a32f3040172d87ecc6b5bd03a8f485c76100d81ed6d954dad12ae5fbc37511ed71db37baa9c2715a96481e092fe491666f037d4623aa7b56b875fbf6ed1bde6138167572f3b230eb06aa42959d63773cddec86117685cbfbb0412f557c88ab6954f4af7878e12abe2413afc858937018de19cccc62985dc77e775170e7ce2f40}
\pessHexLine{08fee6dfc2fe4d28f42659ad1a6d738ea7878423f13e62ebcc7cbf17d4ce1d6d306c920b0f3a07b0ce7478b4cd9f6161835c9ca59172f80a05071015323ad742a05648f727c2d75088b4c60a015cd6cdc20fad986351574ea169fd5ba648e41851e3dde7b88a2b9f87db56886fe1e68b6049e15dca75a6634ee8ae813f153c7c49ccd03b44e66ded647eae60f4fe0aa56ff8cd4c685b74c1b24b6f99db0acab3}
\pessHexLine{f57b4aef5c7b2ac070afd64068cc1d33b73c92cc3964b27acfac6da201736eb5c2ac71376815538d4ba23a165e9a3ce5f7f960a0da61d8de59832dcf64d189adcc6dc94f666644dc869304880498cac0a2311bc299c13a9e2ffef22fd291c6ef5ed347cb670e19be5bfe03dedf0057d15be7b53096f1117723527d9134e07abd3d380fe373117862e6c04ae8bc4f135c76a523634401dd81798c298d8fbbdb3b}
\pessHexLine{4c69eebbba16fd2dc35e7e52f2f8e963fba58a9edd1184daf08373f6222902191b9f18f0766e4a75db904701aa5626fadfc3415ac13337962b88fe0fb75fd7f556efb647c691ddbbe4dd972b713fccd463f6dfe5295d5d4a77c574ebaea4e9a857e21e5b917e9166173405a5780f97f1d285eebb8a17981fc09455b0ff30ce3c530baed67aab496ae75dbfc7e8977cce71e6a64ad1788de037fa7e60d537bb83}
\pessHexLine{600fc51ef8f62059f1492cb953eb6a490ec66de08cbd6b2dcc2e142177bffa01e0013f7db01c589b23c28af860183e5cb9994aea1b7ecd12149459b34c0a44fffea726be5c836ab2fb3197edf031fb6d625fce90d2c102b0b693a90053845be63f20f4b0d18fdbe6bf695859802d81fb6871b7ed6b856ec77fafade2bb35bf4335ef310239de10734e890f256c2b871e623229f1a162f85b618ac551bf5845b6}
\pessHexLine{4ce7ae38b73734c675d83c919c8346295d220b0e1f5d956ac605bd0b410d8fea922792513f1a49c85cfa66f6bf504b030414000000080000002100280ba4d5900a0000b31d000022000000486973746f726963616c2f5069766f7441636365737353616d706c65722e6c65616ec5594b6f1bc911bef357540e0138123d16b50182954d03d65a4616f143581908b0023368ce3439bd1e4e53334391c36c800009}
\pessHexLine{16ca3109829c82bd04c806c87defce3fd12fc957dd3d2f9292edcd02912d4a335d5d555d8fafaa5a6abed05941bf5079a133158ac43f57d7ba781a8632cf5fa86991f7d40ec9055e25f242f06756adbf14459ca889ff4c14c27f0162fff5f479daeb3d7cf0137a9a92088ba548281585ba96f45c2f332533ca0d0f1205090a7596c9b020b966d9345be27340539d247a25239a94bd229694c942a814cf3a8b54}
\pessHexLine{2ab2f2c15c2c2892a18e643620912434d7d132111925ac3e5ea511b8af549182216f5c168b65e1f7de805b2126109f8815a99c541ac985c4475a909e124babf4030b10e4b1c88c2634d1450c55427d2df1a6a75270cc7d7af0b0978ab9cc172294747e7671d1b666afa7c19df2103f223a55b3d70b9909d834b70b4c7f9e693df53f4f0b3983759a37cf545828cdc7a56732cde5a902bdc0fe53951571244afb}
\pessHexLine{d4754c4f4c2699bc8628de78aad7d44f733a21760eddfee1af1e9d8ce83938a5b99fc8748623dd7ef367f3e6b8d78be414c75c9faa22a7df74f6fd96fa6b3c366cd3dcab964fb54ec0b647e6d1d70801ea4f9729291a3da1892a5e4f79b7f2fc6b9178564abe485461d45be5a4bb1a6e4902c5e1a1ce3d96f752e46fcf85caacb87ebf5276edf985782b69559d6ad05e8a32bd6896a001dcac3339b75a04f675}
\pessHexLine{fe71aa403c14a88f61b742d6d04919ad1a03dffc731fe57145a96b4af806214f94c3a774596d19b8a38cb71557e957481ecead3daa9fd0f3656a2208b155d375d5f06a892a2d324d6b2a29c6532c408b54c06aa8d359f6349b598f6eda3e807337fe900e0ff1e3d8331bc358a43388b9d32f4c7db76b6864cd5a1194f76e2f77b603536259d94fa74949972624994920169ce8016f19d794f6a4533e691dbc2d}
\pessHexLine{bb1a1a1c5cae0b5235b9aa0d0313f36e5e027bc84322f9206e4cb115fe34aade94d51b56a5e6bde64c72e42a7f5154ef4bfbbe6cbd6f1dd2b01cd79c2665108a5ce61473f8d6b24747f4f8d193d66ac9ab657795b9068ca88e29d8e9b99c895e6f91a96b5148eac660be9cdf9938353a54f992cb048695d10536614f7fbde55eefb04da10dc556f2c2806d9a2a2311ba4d28474b13f72c622653006ea2362a9d}
\pessHexLine{81061581c3f46b4a55c2f1eb12ad613836abf06dcef503f50131f9c4e86e6d56b36831b12bd0b6b2df0ec79ae7040cf6891da878f04a14be88a240e4b90ec7bbf676616f2d9ede8b53069c772c8e3dadd483216f6ffe048c3ee9d683017ebd54633a6805edae69c1ebe36c99b66d99c882ca2d8d59485d3420d9cf976168a86dd24d405f6bdfa4d19a8e9c8ecd72d94de72d46b92b8110300f96a9ba360455c5}
\pessHexLine{b2d6e8d7e6381c7aac505f9c9cc0aa5b86f10cdb6c4597f164d0752795d6f11616ceaefc2213386400f97e5ecee72d856c8e1e5559787bf35deb79688d6f492d341c590878e412d3a8e032da3885e2afe3562cc60363aa011432a53793b98a96f25752cd62aef357906f2bfc7650edc40657952f5fea88ae581513274d4d82f583b7b2dc8b064e864797afe4971295e66afcdeda8ab6f1976067b9edd6cf5a15}
\pessHexLine{cf550da233d345ba3ed3873e0621d8af41e55727a4ae374f0895abbf659246950655aacad6dfc6b0bb6b9d4787b48d67f7b425276ca01377a651d0b38155a3eca095ffe32efcef3bf7a07b26832e0812cbaa7e982f137830d569a8e768674d67cc3122a6053a4bdb08b702648f67235a39df5aaf9d5b4be7b2225864bc7ef33b5ae0f386ce07b4f0cf33359758db18e22c2f9e6568c7cfa9ffb3a3a3a383150c}
\pessHexLine{dfd7587abd3058d37736a922a37a5d3722fff95bdd9478b633648059b0efd0a0701ab9571c062e00fb9fd9d1039c6cabee9b116299b35317a631bafdf63b36146c14a432d8985dc8449375f66081e1bf801f6556a01d7164b7dffeeb63045e8eef1788414745f203246a7f0284b6116fdab3291e8d85fa93a54a22973b189de034d3b3b9e47266a77e58ebf8194f58d4b4a62be75f336021ff3303ba7d8404e3}
\pessHexLine{28b2857f780fd94b553ab1cb78167c40af53598d7a0fcc8c8756a590f345c1a3dd32330502ec5454cf710bd6da8019ce3a1113852c287b68701289b8a54f3ffdf9c3fe27c7efbe1f1e1d0d3d9fdec43ccbe5667e9b2ed1bdd881cf4c79539de13d162740e0306662d99b71659de825cc65d76535a6daf12f33b39f5c888c09a7999e1b9aa899c9429dbbf1af6e88e6e89b02a48f0a91b2e6041f8c85ec91d34e}
\pessHexLine{22c54c77458fe9f8d75ba8051e31d3a261a3d38afa39bf991834b570b08b6a5727238065036eb77ffc47b3fff439a3b179777cf0517c1c07fd961510096c2ca33712c7c5d9a311b08543378eb01a817b6b0cdb8b1797afb0019181e9767c1f78b8f92be66b886d12778a5a941fc65ae7f01e2bf2055beef19e35cb11c9c70c879c11fd73a064161dee121fd8b0f773b591d690ab034b5c811467ff1927f52b13}
\pessHexLine{56171c1b676b192ecd44e6ee18de5f9b5c657baf2f4f293eb507406aa092fcdde3fc3830e9c1fa557ce66a0def648a73b712be05b32c783f289ff936ad1c33aa5818a4c106e3991766131c57eff3fcb9e03862e2ba05e4afdb9bdfd3ba1c74aa8d4d184e07c324f68ff13de4ae1fb80b6a334d1bac30c0e600ac411c9034536d9840305f5f39385e39f361fd7e833a7a9452a6fda17d8513d7fbd1a2a13e8073}
\pessHexLine{37b33545db76cf77fbc0d1ceb48ef6389c6f80ceb919712db86669735184317e6dcf3b484d131d22c9a57b67dc628acdb1c983aead389b143a18006269ac99394db8e566707112f797fb7bfa0317451f10411bd2a30f8f9d6adeaeaa0077dcae7205b672552e003eb317889117e8e9f9c3fa7ec0843b9afaa14dc44f9c655cf6d86cb0ae70716a5b3d73cbf73499e90c269f7f21bfb295d8d007f2ca746e1c1b}
\pessHexLine{45b9906678d1c66076ce68b583cc7a70fbcd5f3289694d7e5ec801b7080166cbf648e24e68e712b06f2d593c3622cc2d0765d3c42cdb5b227421e6a9b948c0613fd8fb44efbe6f6b0b085fbd7f77ff7fcc410f5a9b2a1e0fe28e6dc68fead3edd1ebddbfff8f9a55f154df39df952631bf3601a5792c6a4a00c3bfd1df8284c3e12af7b4d70a407789b12fdde55a84854d7a5f260a9aeaede47790ae277c51cf}
\pessHexLine{7dec7a10af07e520c6ff54a23b7533378715b806491170b1f4616dc7acca9db5cd39473b97f360aa92828d0e52be35ed5097f751975bd485c866801e832afbe6ce7ebcb1770cb41965551db75ff7cea21befa757a3ac7351d2d691072da3653520db5d57d8e72e05e24dbd850350b808640733d700d23f0393312d73bec6aaaf642b022ba37dd4c4d4adeef5b61b9c3b64e55d64d521acef5d571eb83fa8042e}
\pessHexLine{22aba304f8c7785b4d05c91a151b1fc710c0bf95b51fa8e9020881e14cd9ba70b50c63f6867357c031d1792cf1886e132da50178db03a2afe3b46c26f5c004fe8fd8f034cd8ecda64e5fb33137602eb1f8569cc72b37c2372a04cd861fa4c7ae0e954c060bf439f69e0b0406044cfe1b2438e80f51865cbe23b1b379902ee78ed8d8a94bbebf56f1609a48be3408f434003ca4728617d3c295bc7e8bb7576b52}
\pessHexLine{f392eb05ffadaf5fb718db3aaaa943319eb5521a9204e4d091e775f28a4dbac5d3a8c4178d450bceedc182ce5e771bb7bd5ba71508d90a573d752a9c55cdadb85a21e832aed2b281694df1dd642d2876266c2372af273192eefc19f1bf504b0304140000000800000021004934d365dd040000c20b00001b000000486973746f726963616c2f5069766f744c6162656c732e6c65616ea5564d6fdc3610bdeb57}
\pessHexLine{cc516a7795dabda571800469d10269b38803f460b80457a256ac2552252979d76d811e8ac2b9b5879e733190f66fed2fe90c2969257fb4080a1b36c519ce8cde7b3394ac1b6d1c7c29add34666bc4a5746d6e2255f8bca463258bfe6aeace43a7dc11d4fbfe12e3d95576230ae3e3f3d5d19ad8bf485cc9cd48a9b5d14295e0bdbf04c787bbae28d302bd969d7478e742314d80cffe5f05c6e5ea19d63093618}
\pessHexLine{ee0b3ad9fc4a39b111268a1a233bee04b85268236ac8745db7f81c6f61078fe125be163cd7ba4af021a707da3f09cb1d3e3c3e81f52e026855a1abfcdeb42939a34ba6d5c6c011aea4ca5b6fc5001ba1b0f04a5e49b5c18897d295e8f1132859c1c953c8b81516f79f7cf6144c51791306b2c0616b4196e8837b30faf5e72711c2a9f1dc1a76f61098fbc061bdf66b8bacc0d9569b6fb5c917b23c8fa25c1460}
\pessHexLine{9b52180fcb0c9438c7e7fdaf7f223c2798258e6b6e2f2c6cd34aa88d2b93b490951306e2a255d052de5c6432c7403d982d81992449eaf4175259e142ba8e572d96145fda219f4ff25fe9fb2ab718329535df8849e2d88a4a644ee4a76d0d18b7f5476f92248a06f2d752e99a891f58566a6df1b00233260856a0ad135069ef6246051c48557352cd81d42b61f4017c3363d5b65986476f536aa6940ee70f9cfa}
\pessHexLine{5386f60271bec805b55828909183ff13b81c75ce4d8e6ffa0108c72599066611834b3bb0ec6b89f50581c42bae3291bf11180263e704965682008c7b5671db334435a0790839409a8f9096bc13a00437f063fb331680315ad85f5fc384e7710f3357b4339eeecf97ede83217276ebd87a90cc3490f2487b390e31c5a4b24060678d3543b886b51339f2e4d93b46e8cb7892dcf10c4777f79b34fc56451f43e58}
\pessHexLine{467ab4a0f0e612cefa29b3c0cde3f3fdbbbf693af02af37118963213b287e9f0524315a15dbc9579ad335d30a9be7fa57a37a91caaa525003a28f157ccced30b903ff6842498b6d8bd53f618d1367d037d8122f06c94edb8ea923e68567245fdf64097f9979a9bbac1c4dda1368f22ab75ce50fee33e6112da6f246f0e493f7e036cfd1e014d4a1e470bf358214a4ae76d330cabfe898db38a250bd8fff6bbef}
\pessHexLine{8234d3ad722b9a09212f0b4ee7d372fbb4ccfb126763cdcc17796baa306077ef9dd01a6c8d21f20f69ca01dfd08213adcf7b0db73f81fddb1b6f7c4f7f718d69528b5cf4340c78eab5e3529192bb055be0a8418192b1171ca9dbeb2da83a9a281fd5dd682b514fd2edbcd86fd1395100e2e94540ea8f1e2d97f02c732dafc0f05cb676994343973dceb71a6fa9827841a8fc15e64c4b3110f54a3abc4f1c86d4}
\pessHexLine{2685372896465f0ab36c8ca6590c01cd129561417718822b6cef066fa0426280422a891414bc96d80fbaf0c3402a3cd8d0278c4d61f9681c9834d137bb0f27e87f4ecd7885e6807c1fd0d746e1af7f81c653bd5a4013beba90441fb542efd7c4d99dd9eacdfbeb3f0e47c397d5e19b2d0d6f7a7b5ad381b737bdec5f7f14afc25cfa18d74146a9c56fba643ebbcb352a34f9375dc61d99691474f7cab64f18b7}
\pessHexLine{cb2e491577cfd6169ec0f177939c7706fe11edcc1a8af53f5eae83dbf1c36eddc4ed53bab9a6e9a97586cef11786aec5864fee00ba7d2b4783a6f243b9721425eeb7a964868d50e0a01971a2487788f04cb307e858619d410ae53aa2618757d670a9071f1ae9fae2dc8fd728122a7fe04bfa1f504b03041400000008000000210042cb91be62040000390b00001b000000486973746f726963616c2f5072696d}
\pessHexLine{654c6162656c732e6c65616eb556cd6ee33610beeb29a6870252e268bb39ba75811468d143ba31ba812f0b2f414994445812b524e5d43ded6151a4b7f6b06f9077e8bd8f9227e9f047169dc4d95c6a20a1382467be99f96648def6426a58fef8f66dba94bc653f535547dc497fa1ba6e78965e3415cb244daf64c164fa03afae7a26a91652a5bff2ae4a7fe29d623a8a5e9d7d0557793ef4b4cb77204ad03503}
\pessHexLine{c9142f06060dcd58a38cb4e04af32ed7c03bcd2a26a1e75ba1410dad4ae1ec55d4d196a99ee6ccc3a268cd62bbb42a22d1b30e548e43012198282a5809ac63b2da41bc8239386070ffe92e81b847c1fda7cf09cc1711c0fdeddf30e0ff5b58cdec643b4e7889df5fe3feb93db7c06dd30c3deae035200c06df44114e85642df4061e396a7a190a10417ce9b1201040ddd24c6f3f426f312c67d0bb64e0ce3af3}
\pessHexLine{6b01d88f13d87838db266947f545a6e03b387f7f89fe59adc6a7bd3e8f6c65247fdec12acda92c4ee2a51de1741498c30bc876a860e84ad114fe20cee50dbc732ea49828928bb65da338a74d6ecd11abf820aacfa9373fdaf7cd0e02a50d2338f855248714a8ac1ebce00802f3dba33844324529c6a40e8bad4b9f87e572989c3e40f5656413ba2dd4db4098ed484e155380b49f1b7bc1dabfff20c133a561fb}
\pessHexLine{2d28acafc325e31bd7c8a00f44f2aad6a86106bf3329082d8a59882413a261ebe03400fb8d6231c5fbf24d73d1345c71d111cb4b458cbfa4c13247a242fc86a56ad7b668c3f1cbc4d8ba922469c382382ef0cf86c6223e883ec222a68e25cf6681d8f930ab8775f4948aa960c4be4d3c57a8568923cffb739bd67895f296560ce272e810f9e2fbb03cd1019bda9390f063721b34a069852563f5dfd9b40787fd}
\pessHexLine{9646d002e24db0076d96bcd1d8a8acd1ad316a14e1076cbc493c5cd32d032d346df0ac038d1b0c0f378e871e391e9d392b1ba3dd47cfa608d36fa96dbef79b61352aafa4184c7002e78e1a889d8504e336b1fb615183cd0a79505901c5f29a76a8f1a0ac5d800cb0c17447128dc579ffc75f21534b9e3179c31523a2242ded15d102e26abec0a39865355fac70d0384cb813cf3e1b680e3537b1f63a5bd6baa0}
\pessHexLine{587dc82103a1e68943faa86473d1551264d94453bd6e3cdaa05f101f42c27d0c9f497598b6a05f7cc1f464de38b4179988c5816bce6e8a75863ea5e7ebe858151a0c7843881ba26fc47ae446ae02321910ea83ef5aa41d1a3b62d89c10055321eda31ecbf9c2e8c6a494f385719f18f75f27366966be31f38958fe98db69f7bea13ab55dab614092972e79cf127fcbd8129a39b21bf7cc1a8541e14b03bd34af}
\pessHexLine{8c33b8809277d86cf0892237620b9918ba0244675f1c394eb47968f442487735239105cf997b5f8c3d28a3856f902fbbb2afffff4b1bafcc907fbd09cfb56d7c53cdfb8e7372fdc4557efaf8a6353d0d3d35f397288f463e9b842157b4a49dc23cc5074f9c155e2597e632a9b3e4f015e0abc9ba9a19a25e1f901745eb07ef857eda7bd8b51fddbf23eeda423f523c3d164f1298204faab2c580f7310667d4e3}
\pessHexLine{748c52e46612450c59f5f423f43f504b0304140000000800000021004b006946610300006d0700001d000000486973746f726963616c2f52657369647565426f756e64732e6c65616ea5554d8fdb3610bdeb574c6f12b0ab14391a75810468b1459b62d1dd5bb01568696c112b890a49c97693de8260732b0af49ccb026d7e41eefd29fa257d43598edd7afb81fa609343bef978f386d6756baca70bedbcb13a}
\pessHexLine{5755fa1d3b5d74fcb4cb6fd9bb287a74fe095d974c8e73d314e7add53593b75d932baf4d43e5b635be64c78e96d6d48435c1d54a37aaa256f7c6d3dad8c2a511bc6ca930d4c064f945a72d936ab60497c6d2c2744d4170a810ca9359526eea96bd4662d4abaa6397d2f9a3a85135bb56e54c975f5c5dedd315b48b4ccb0d5d4ad02779ceced1a56ad93ed5d69785dad2716dc1c1a53566997ed5785eb18d22e4}
\pessHexLine{d22bcf5285b15c93d33f30c5b7487c46cf94bba5e1cdcf34bcbe4f28de38d8be0171e120a15944f8c4965b0b361a0f7a7abe568b8a49f01b97a4c1dbf0f61e9bb4e266e54b9acd69b105523745970742e177ad7d09db2b6a7445f3cf9145ddd2f3139e6fc22d34c6d14680bac4f590076f54ee29bef2457a6d999fa93644cf74e3d8fa0c49c57e36ff9b6451f56c1ed658f6b3f92649526f1522c5df2a9fba2e}
\pessHexLine{cfe125935f844da268a2ac356d578dda88d77b8e86d7bf9ce02ceeb10f74eed813295984001dbc21c025933e4973658b0798aba0165d6c647f80c241a97aa60b0498bccaad435fd8a7a8dd6a480b95bad49b2f851f3f5e81c383ad141bccf1cec85639a97f21724dd30411ed9a9e4b757b4701919965d698a26b8fdb114c99c44dcee8f060ac2f9cdc90c27046533b2fa60e04216542ce5f258b1b2b2efe99fb}
\pessHexLine{973bee7f1c992f65db0f7777a734118741fe1a6a58a31fd293197d0a0a7b1aee7e05eaedfdda4112f5ff95b3945bf60f8a5af83d013b3b64afe67a27f28fde80cc95bc50285292217ef1ca544538f9fdc32814088a0eaa44e839f5633d2161459dd3cd0ad0001b9319defc549e4da89bddc1d8abe1dd6f40b6c669e4a9fdf60cbb7092d5a6802ed007c715e79e8babae968194a0c3bbf75356a31b142f99eea7}
\pessHexLine{6ba1f170fdfbde1ef4f568a68e749f84902fbb8f185976c03c308e3253fd7997a48df24f168e3ea3c7df8f02189fb8490581d87e7cd961db2933b8399e05695a984008a3ec9309dafd47681c864f2cfb4916ebb4843d0c6d8882ec1f27c97eb4e44dabbc8c2ae65cbef178a263a6e695fa73b9f2768ce526e3630860785cd1d0256549c448fac4bfd31f504b03041400000008000000210016d72fab50070000}
\pessHexLine{781100001e000000486973746f726963616c2f526573696475654275636b6574732e6c65616e9558cb6edcc815ddf757dc2008407a5ab43d3bcb92050d64c101329346ac5da343b0c9ea66b9d9245d554d4b4616012619687641802c83c9c28be40bb2cfa7f497e4dc5b458a2dc9190790acee7a9cfba8734fddb2deb68d71f4465bd7189d675532d35de3cef35c597b996d757533d10fd65ce8dce9a6cecccd}
\pessHexLine{5b95377531337aab2693a747bf203f8099a3960749d785baa66645ae5494e56e9755b451379687b29a1a5368c6a196cd92334a2593d7595e5231d8205b61aad3563b4bfccb7ea8022bacd375ee60c3a9b53201b7ce61a82e2659dbaabab0a4180d53e41a4c62ce98ec664a1fb42ba96ea86a9a969a0edbd9c36d53ecaa9d4de8e8e9a4ceb6cab619e066afdfbe4d7ea7ac2e76ea9b5dbe51ce4e1aa0d32859f4}
\pessHexLine{7852b2e5d2a88ebed1b5a5e3537aeb8ae40a417e9bb5b4ffd3278aced91bfe184f26855ad152e02972742c9b628adee1232fe0fd6efe6e7196ac95bba05fce17fd165d15141959f6372ca3df203302bfffe1af823221fa03cd1774fa8af6b77f966fddf1716531802f44154c3ac6f758862a3b8cbfe3f1ee579139162f79d825c05486e7a228788c2f71d2ee6c491d42412e7146db104e6a5b958f3c8caeedc8}
\pessHexLine{cb831005bfc78c7a77ae9107c0bb46f69c3240b2d295c3a945ab5d4d3b8e6cd7fb78fa2e8e13645d19ab24a81ba082883b392080c9e14b166a5df1560b8ed3dc5b9d8ad1854ce31c2d75c806e9b2cfd5f226cd33ab40acf7f0babb332ab3fff9b780658c069869c054ef17b4b3ba5e03a85f57669da2121879830d46513480215adafff80f4ad8060710403d847a2f10f4a8a511c39827af2bb53d4bfd714dcb}
\pessHexLine{433f843de0ff66d752e40bf5985e5fa34a7fcd5fe203161acac1d9cd7084dd7064f4db56f2fa6d6637ec6dd14c3c7332cfa8408f51747c1c28ffc4ea8f8a5e09300853a31c519faab26a201fd7edfe87bf5036df2cce6454fc4c54ed8c56768e798c4b200d208c4520c58330ba510561badf9db0608054979c1e97288363a5ee8ebc79b3abdda380e6611aa2923f76fbdbdbfb167a563f28b2fb0b0fb87f90b0}
\pessHexLine{d8a70ac467ae28a7a1804ccc2804cd2e76319938c933537cf57c607d5e65d6b2668723b9b68fe5204cb6acaa98f61525711dd6d5580578c325afbe1ea530d424036189107c8b44fabcc8eab010a3a95f9c6c5b43fb9ffec9952dc303184f94ddd4acaafd4fffeae1a0d1be603e9f84d3cbfe284706bdb1d44f24c900578176c78feb49a1725da02a252d3b3e042c5ebb12f89ce521c7014a175f0ed4c7787a19}
\pessHexLine{ca5b5d3bdabd0c3a74b91054f381e6cc7d5d4c2539fda694ada7cd2aad7159b5c2cfe1346528155e0737d278d1078b9b8fcd41d4d6e6dcac4580434c3dedbc52b3e01ed06fe2b506f767754373b9b3c2c6d46bf274849506e95d50e6d8e690ebb6b1a313912830d413a09be2f4fd49e76556af15a5207cfad5f3894f45a9a6e39d72929c0526187e394ac5354a116c26ce64906e3ede387c8e90e666abd659cc}
\pessHexLine{9dca119dd312f55d20a6716f62eff52f77540b7260776d5b21d5944d643f8e543a0a82910d19e576a6667d654c1c78aec1b72d2b63e85ae0859fd25bee6da4e3e16ea3179d527f4e72ae46a2b36ee06baf3c5cab2cbefe728ea0fa1818b162de2dce4e2d6207f9a0536bccf2fe87651d0056ea0353f94ba4864ee8aad7b7fdedf7b439b99af6570aaf8c3ea7754040401b7124f83614d49708e5cfdd2f9e7122}
\pessHexLine{c970ecf601c4bd664c9447ca86d918458fdea2ea7dca9ea67ab5c232c2789c3c1f8c89421f875b6dffe3a7ab50da32f9c6171e1388d362e055d9bdec89eef79ca65c306f5e7a968ef473a94c90d0ac6f813c3497852d9b0fd48f0362659ac3b60b1240e9a2d796b2e34269962ed335579d9e96f8e932d65846953a0e118faa0b2e0c49f5fccae6ba6755775f0a4be6a63e0917fcc306a6d483c00dc96571c848}
\pessHexLine{63af573f5fcb83568921f693d540ad341a05f1be72ec65f85749911f5a8ae560a667a997965dbd6ac0294fd15e59d68b3bd18986cee4d5d5bdaec4c79c2cd1827875e7ee04fa3e2e356948e23850bad7cdf9779983363b382a041397389153fc2e821e4157bc360c1a445e83202a80d75ea84424f094196b9657162467a7ec046f9ff1e4a148e12a6a0ad069053de3b056fa1a7378d6adf10cabfc2bec408e60}
\pessHexLine{1b4cc19affd957dd49d0cfc88f17981916782d0f82e6e304d8ed1fc157aed7d9d424f282c22c1fc0b6753758304bbe0b5f02d4c548164b36fcec0482142df99de8f13e0ade58bda65177f4314eeacc9d2fedc9d7bfbf88fbceabf0ce3f7ff6ecd99343c113b57b7281aefc135d3d99c9d7e1b9f2e2c50b08cfdfe3a7bc519644d1eca00f30fee9f5bd34d0089dfe4f99ecfa047a47bcb5d9611f22a5b751aae5}
\pessHexLine{913bce3c90eebe4668eec71731cd68c8b13f0a4e2bd22969f46981814c18ca16fc953a0c15ba43f1a5fc47da92ba56eb149c02422ae650dcdae94efb6393d24ef1d4e687943be80780223145414ef0b4370d72501af93ad2ad1aaf71356d3641b71eeb2b1feeda4ccb8dd45dd8c597add7e32be4a9c31dc40440c749cd66a4429f6d5a8317f814c081dbe3e3279e2814e363ff7bf05f504b0304140000000800}
\pessHexLine{00002100ba813b94550700000c1200001d000000486973746f726963616c2f5265736964756546616d696c792e6c65616e95585b6f1bc7157ee7af387dcaaeb25a4b441f0a216c2033166aa071598a40811a0e31dc1d6ac7da9b677649914680000902e7b540d1c7bc1868f23bfa4ff44bfa9d99bd91921a1706e49d73ce9c3997ef5c24959585aee84fca5485569148c3b9342aaee55f6ba977a3d1b3d3dfd1}
\pessHexLine{4ccb5268495522c9c8a8c863a17724b4163b43451e495a179aa488128a8aac4c65058ad2a63a2db5ca704f94321c5dd23b56090da98c2abee83864d2a20aecd1a89b5cc650a2354454910724f2d8b256459dc7e0b1f048e5248e2d09e9324d61a296120a0a1dab5c54d2101b5e8ae81677555e1556d95ae50a366a91df8674fa6c948b4c1a08499abdb8be6e2370253295ee464529739aa94d515d46913486a6}
\pessHexLine{9d790de12b654f30e56f78d7d00c5ee9e74a57492cdafbd03bd345b10e7be1d1c854ba8eaa1a16ce84860d95d486bc2d6263e882fe8c9cd0fd0ffff4699b482d474431a820e06bdb7d2dbaaf4894ddf70c5f572a37b26a08f363428e406465b563c959f8aa390d187c633e64d864b2f8fd87efa8c4cf0f340bca70c6e4963d6fd8dab2e781eed8dbd23a75f6c5968d6e0f0b67f7ac39e21384ba44fc8edeb14a}
\pessHexLine{f1390fca137dffd34727691280772111a70b5a8954008bb13d2286f1843de1a8218ecc814c8c9b5b13a632bfa9127e3a290a23dbd73b4ee8e814b74fb4c6c000b80c25e3934785b33a65d9f3b3b3b3136f164642c79f3f14e4bba6ce42a3f6d22768a3ed8913e6f72cac5b2525e36e8ac4765a0082ed5081bdbf3899bbfb432877901a6d845662954a7a7f8cad6fc99b32007af859091f25d605ad85004d4364}
\pessHexLine{7fd2c0286c71b28c0ab934085298951a321db09ed031ff3f74cc0f74c8bf4b5d806b813ea1fb9f7fb1df485f98cbcfee7ffe7524562b2d37948a954c0dcbfc9e83380db72da76f2d96dd1f39c6d310bda68bf3e09688638d42bfe670e396370ddd0bd03c50e8e3b878d4e0a3fb2baea6446c24257cc44328878ef499a32d1c4d4b342bc9be7a40e296cee80bf25aaf4ebc3fb8ffc6dfc0f693f1379df5be6fad}
\pessHexLine{c153043daa521b55edfc364cad5f57dca45d3af0f195165b9be3d6bd56ec5a5695ca6f6cc46c397704273def6f6044145a669415719dd6e695246f8f484c43fb82df07c56b24186ffbf03cdc8814dc093c86abaf048050a7cb5c2ef756186e1499bc113ec7bee9434b7bafd4e8afdaf96685d9bfd60a8ba14fb0e1f59b4fb32196918ae5271a318ae5da8dc185adbd6323dc78691ffe1f01c13c7de930d14775}
\pessHexLine{7f406ffd64ea605285ab5aa5b1abe8ee1d06393083f3d89928854e7733a1746b619b5d36f22f25439bbcaf85b9b532fff917b5df8d799e55c03119388bd77c3fcc50545eaad6d50b2bc27dc53e399ccf175001251e3a4207237ec59d87e5d55317dc35bf6f0e87c5c506a162306b63b05fbcabd586d3134f8bfc061e3a028a2aa5250cacb002183a92773696cdd2f3bea4cc8d55f4caab3e6f200308dab1fcc6}
\pessHexLine{8d4bde44c8fa52b2b92fee4454bdc4e272c7a766af785e631ba94cf85cb153d6e4ab90f71a6303b6ae73d2a8f4c91fa1bed886e701ff1c0747b75d6e35596628f34a2b69c25bb9e3203f3b3da5cb35fa39593164130b147a5ac5c93181dde4a2b430bc7aa083f20a622cd1e5c56e69cd76356af63c5ec4ec0298202a711b9ee1b2c6a618bb4f71fc502b452c1fc3549359b87affe33f1e4922531bdc75b07bba}
\pessHexLine{10c273c7a12bc73a0461c363cb98dd26f58ae1cfe5003ec7bb12fa06620241b779e43b764599580c76680dcd2ecb485819d6f91a42a82b5b596fbe0c570a41eaf367c588860b35a027da8a74993b6ffe1f033603b8a3229c51acfae2fe878ffea90583ed0b7ea3990e2b849c35d6b1d641ae164b77276fdf9a7bd208f8d4bf33ea3aa7cb1e4632b6ee8739f436c334e22cbaf320913ebdbf03bdcde1b7aed013}
\pessHexLine{55596d0d3ef684f13a31e8ee74c7e0b883756e844dfa95e7fec3bfc118b78c7e46b7c394f3b57c1c1ac5aa12b00c1d1df10b9641a2d19c59d441cce66c29df2dd984a55aafb181106cecc6b17de420852e288fe770f9e05fa2a14a721f601b9204f58c1fb86367c471bcd1058e06856d3198b1f8525d945d9b04e96d9f8841a77491beed788b8729bb6871fee868796ab83495c18c669e744415df3159d96687}
\pessHexLine{e07832af33a95135e4d92d96db1d334a06e19894ef378cc3f5b6994f0dc63b9c78fb000367c36366383d3c4f056ffde016ca26bf516e6ca0f77813b5a501fe511b75fa3c20a451e15644cfdbf445d9f8e2caf2a81cdf5abdba2bc35b5782f805c6159e55d361d82820efb57337681a55d077b3e0c1600f60d89b1e42760c3f55b1efc56a508ac3298ea99658e17e0fd8bb7a14ab16263053c596d5869258df6f}
\pessHexLine{17df80d5c1e8a82aeb20a903f9eeb02831071fd4645791b5dd909dbbd6328bc5f183ad6cb89771334f6a8e72bdc2ca2b5607ab3554a22cb1e0b91c741bcb9b8039e327783634dced25cf6a27c9bdc08b78d7b8d437c45b45b8c67bd20fbe5c72c1b7ada013f15881b05bc44756233ef7fabf15bccc2b792375e8fe6422e3eb3ae3f07bfcdb1ba05da62ae2faeafbe15aa446fa16997e6711f63c094c0c7e1fb4}
\pessHexLine{c7877fe9f82f504b03041400000008000000210054f89f910d0800000313000025000000486973746f726963616c2f5265736964756546616d696c79436f7665726167652e6c65616ea558cd6edcc811becf53540e414881a225dfac8512d8e3185ac4b1c72301391802d143f688ede1b0996e72feb23965b1706e4180cd2dd81c7cd83c4172cea3e849f25537c9e148b38e8118b0875dd52cd6cf577f56cb4a}
\pessHexLine{9b9aae94adb551a928e2a9b42a6be42bb154c576a47e8aff4237656647a327a73fa3895665bd565652aa57d2883b497a4e75cee73235b29634e3eb32a34ca63a938674e9f8562ce5a85eebd3caa8a5a45acc0a49855883296ab24d55154a5a77b5323a6bd2fa34173687dca25056418a131cd3e993510959b612a9a4c9afafaf0fed8827c2805d4b6347ba9225d9143f19bd50776f2b680ce35ac644ad74fd3c}
\pessHexLine{4da5b534d6c6c8b4c6675ac24be54ec26c7fa74d666922f0f20b65ea3c135b7a294b2b5f28c86063aea0e768b4124639a3feb0b6a42d5dd06bb892eebffdfe8f148c71dc2b46ee46381a95709a5e568df74626e75415a2c45df781093fff56d8c544284317972322e73c471fc713fc9de2afa7750f4c29c44c16302a4e45857f459619d874ad761227781a5119c7529862eb248f631fabd18835982b63eb2b55}
\pessHexLine{53b08322e3f8159f430a363875ca846c8ed19557aa90f5d778c2dd25025734f68da41de8ee0bb03d76226f9c8dbb90eefffc0f82e192ee3ffe885b84df3f9180c4eba5288ae75ed9a115199c1517b2bcab739cd6111929b2c772bddb61741f4bebc41305f3a6287e23b7ed954d48223e8f57a2c0ef53febdb41a98dc1c0b48bef7c4b5ac6b55ded9cf3a63e8d8dd81addecea87737d8410bf5d76cead150fa68}
\pessHexLine{ed1e9b001b7aad717b25907a481e6de4d2a324991be1bc40c1141abe524094836348efdf40a565556f697a4b81041764baffeeafce0ef05fca5465ec828941eac85bba709e0c82297c5e00c2244380cb6417f7dffe3d7c3275cf974153aab936cbd7c8ea69182f05c208bd4b3274f94b9264d8d5212365b685bcb4c0052e3478b6a83ea81480cb7bbced5e8d889f80851ad5a896993fcb4d85d846b4ff54c4a6}
\pessHexLine{d5db4a3a259254cb08a6fca535385e3645629be52d3e62d6f4bea582c23713cb256f3ad052cd5951f624fc76eecc23a050d25918d1e0e599d68574428188c7114035cc143b1feefb6c1e05775a678edfe7dd8e01da3afcd9b367dec5e767676740d3271a3a19f9ffc8cde3d8233682f0cd7167235f293996b0038683474b36a9b028cd4ed3b54212e6f40dddfff0a388e406109b36e5fd0fffc4bdfffc8b72b1}
\pessHexLine{929433562930ceac69e87e064af107de9a5895b833dbbad00b7adf67cd2d35163ea53c742ee0a0d95caf3b139dcc23865e12f313e6dc9846d2dce8659bfe60c84d4dbd8b907415136042ff0e40b652a2887a8237c2c0b25b27a684cf93b2590e00fa009f7b78025aa5ad6fbd4bd8a95c1b68e76b8e93c644cbc40769dd33153351a57ac2074f78da135c79f4729f92eac91b275642536e76122586db1c7a95eb}
\pessHexLine{3a957f2d6cc963f487f5a0b6665c5fc3bd12990b96423fdff0db1b5f507d903914bf6fa4e974e7cbc10c3dd11f2b272eb0a781fb225b0e247f0a51b80e4a347d7085d8b6c5ac072cfff1d0f065615feb232eff892d74dd41a583e140bb19052b57d73ec1d624e7e7d5fdc78f5032962522266dbc905bdb251affe1143b09baa1a74917b2b6b146461b6fdcca97bc13380c1520b6dc4e3923c7f1cd0930e99807}
\pessHexLine{ea7b4dce98161ccc5271a5aba610ae383bb7b2ecda087823e822075ec2ed3ba1246ce539332978237c552b64c23f46dde59cb60fe9859c33393f0b3bd9e3d84a2e4c7d7ce5ca67a96b0ad09269eff8a13a315fb9d38a4ff6e7c13b17bb560fee630bdf52d8f8885ae3de311a62d79c079078e0d059a38a0c79f828127d1c1e8368f58520e251e68616eef91dadbafeb88f45cde61c68cb6522f18e1d7ef29874}
\pessHexLine{963d8c3d5bd7ab455df2d2702ae387b2edb5fc7c53e10bc89cc09719c012ff345c6e0ef13153b56d91813b791302d07b33b8b1c3fdc79a43c040ec5af46ad8a38708cdebbeb41e8e0ab784599c0f8e2f30936fddd103684074f3e9f3e20e9b429d2fafc512d37b79e7ca62b2d4a57657d1968d4650b8711847d1b35a20b828bc8b285fa0b6b2367b768fb82f1c8b7cf11f1625cef360d5e3e412d00d00e696f0}
\pessHexLine{7de8a807499ae6a2c416130447af227534f2cabfe632e1f19d569077ccd765ed5f49f43c41e84b797790bdcc97e8ba2d8ff3163dd0f11226a3d50e529ce112f4f627ae85b8ee65ea6d180fb95370cd212f8c4bf98bb689cab9c210eabaae61f733beb1d7a8122d024202157d08a34518fd2af1adbcf74b3fac7a5f33602f29e9e1d3b15d398ef295ef95ded47cc13be329ddf0f6e7f7bb8c8090852551f04c6c}
\pessHexLine{d12bd57ceb763eb94231b8c01a90427f35e7ab7e7da830128cb401a75b2cdb7586a18a373166eb7549f860832cec5647e3d3a9cd4fde19f79359bbb73e1cc4723e6fe060df0d2ffbbec8bcade33ded787acfeb07b53e15dba6c09b5cecf6886e60f069bff3c38b637b1377d8120e16a276258ada5bfb75a125f8d6ffd9a5600f72971806d3a2cfab9998292cd4b54a13d4377646ff7a7cce36766300c121b01b}
\pessHexLine{4d23c7907c8339873978539429e36232f2c5ae0527fbeffe6fffeeee8703429a6b8d6d56db2111f0aec34e3dd7dc1f96b4735fd21ccfedd97ee49d0c0b82df11c3c7ee7d304df709efb314eef87f4ada8e729f017e30cefd54cc13f12cca65c439f44d2edc150c803e1bba8917586707bcadb8dec61caca494890bbf988547de31e444393f5db125fd6e218ac48dc05fe2a19f76cea8dd90997b6c83080e83f2}
\pessHexLine{907016ba0ad68dc7a18fe550a8db1b9cdce156844f3b0e7fbf1d6c06623c160e538a3feb5538e91ef7b3cdd56824cbec7ffc7fd07f01504b030414000000080000002100be7442674a0a0000ba1b000022000000486973746f726963616c2f5265736964756546616d696c7944656e73652e6c65616ec5594b8fdcc611becfafa89c446a29ae76801cbcf126586d6448b0632f242139082ba249f60c5bcbc72c}
\pessHexLine{d933c3d9b500473104f916044a7232ec83813840eec9d9b9eb47cc2f49557593d3f38a14074104ec2ed9ec7a577d55dd52c5a4aa353c508dae6a95883c7c241b954ee547a250f9e2ac9ac95a8ce5607078e727700a8d2ac7b904dc3a56a5c841955a8e658d7f27530d695508554223eb996c4022e90292ac5209528c20ceabe47290cb72acb3109e641244a2a7c8448b1879a632a95262d5c0a4ae9ecb44cb14}
\pessHexLine{46755580d20de87905132513e4ab2bd0991cf43adcabaa5c8a120ad15c422c47552d41b632996a5496b6a2ba29ee44656255eb2c150b68125196b20ee1cee1a014856c2602953cbffff8f1bafd836a224b38171359dfeb68cfd5acd2a709aad2c05955d7a8a9aa4abbf04bc56f28ec372815df65d9c87be894f35a15f2816832cb12459dd755350a1f1a170e06a91c4121ebb104af8563f8159a732e54edc3f1}
\pessHexLine{09b4e1d1c1411b0e0703b4070d2cd0c939bb281213e49782376fa06a90ee130c252cbffca34f6c169611be64c4b40d8dff4fe68d7d42f603c07f1dbfc7d382781d1c540d71383858f870b2f61505b570b0b6848217a466bc405eaa4ca7ec04da3996e86691ab6b8a450b73a533dcf239942a87939f43156bca987a949372274f2f880b5960b58be455742deb2a52a351584c206b7f8639880f4f1df117cc31a9}
\pessHexLine{ca06e6245365c89a8d4a44239b9558473033111a19da75268f216e3a5a307baa325fc0535725da197c2a74d84c932454e5f3fb57170e2bd85630408d9071d632994831684d532517ab6872dca34bb9d81347371dba481eed8de58432f463c3cc06d22456eb9f8ca6794e9f8c98b68f9a519ab7051d7d6037f3df5f8b7c2a83cdb4b36cc223fc19a2855b36a568862a130d37ab6c243b5ec04d89af68e08b6d8b}
\pessHexLine{4ab292762fdc35b6cdcb4a499b975f7d8b99796c2b865ecd939b87baae405ee1232a8b5144cafe196b2f0d65ab71e187bfb3f1c286dab88003aec5a58c7239d2b728765b4b8b0b98122052ee8cebd37a0c5ebf07d00416bd9f7b5a57930deeeed23eeeb4c77277a14bd4f8ac65dd0c66a2568ca8379ba9849e3ec3d7d55e133e1f195565521588e1168a4730ca853ecf05c588318c9f2978e85f346b4270c66b}
\pessHexLine{67e139fe3cc21fb3d63dd04a2e6299234a868998e06fccfc1a41f2b1ba96f836c50caa4d4c47d312aea92cbdb3508a3a5f5086c0b51f1648471f45cc5f4d88451c1e05fde3d0f75d2633109691692866c970621ab416f59b092da1cb54b215cbdab4ba55b96d8166574e1be5761676ce0ad97f9f88398ac366b0b2eb87bf79ce2e3611ae3167d1ef1296afbfc79fdf81082c80385b7b235c7a762bad6d177aeb}
\pessHexLine{fb204e9aaa90fcb8fcea3bf08e8e975f7eed1f1eddbddbd7462e35fa891b0b676b0f21f65b6cbe71aeb9df323143a713588b2df431cc2d908880b0c012c444107704d54e82d82590577d657b2288fd93b6ef0b5c80067c22562f0ca12323fc3c86758433f43b1c451c51cef24fffb079c5f0eb10a19d7ed82c8a02d9d77378ca65709a8f71f0d059f1483e378d9f431d51f5e4b290a5ee8d60fb30f5fbbcb24c}
\pessHexLine{d11d84b7d3d148d138e37df0c12a3e14aff748a7ff432e51a4729aa24c2bb5881aea5a944dffbeeea2c7027d8208663c545465d5a3f2358cab2a25c79a164d6fdca501c7b5cf61f9cdf7c8f732c8945e7ef35783a2b2c571113eabb1e3e6e0d9bc11f0b4b32498f0af0e973af4cca46fe86b3952e8206650f7127e111901382b64a2a428b9c881cf93f77012717211c6fa8cd952e62c5ffd9e723368b26a0e0e}
\pessHexLine{fb8829cd6e931d3cefa2d5017c36b1c93589e87b20af2ef60097c900ef1a53df89eb134a1d1f6e10390d9ac13fffcc7fa9ddae6fb52964f41071076b04b37b900f53ec2f8cbdeff87e8409fd2d6fa4953db309ed3bd9b93cecf1cace8918b576415981eec0b8d167c74f382b9209fdacb84627f240d4419c07711d94f22ac078580eb6e520ed14079a6b723fd7678c4d53c494a3267390498f56a68d33cf8b60}
\pessHexLine{6395655c041be30fd73d90e42ee54c426f614f8b330f430f971678f8a57bdcb175885c0d4aedeb6b36227bf2c39b6d2ea3088deb627dfdd4b46ed36a6fba0eb99d4b6ed3eda1637f0bdd11e009b6fe1f17e22c0fb2ba0faad1a48f2acd056e64db8d999789b1c468a87586293e95f1e916fd3f976a9ce9f5e11c657974f2c459ca7ced868350571f298443ed4ec4456479dd6cf37ae1fa155d8625f3ba13dded}
\pessHexLine{5ebe7ae39ce1d6049ab98c7b24c9e9a4af72a788584ff21d364d7fa516cbc00e362df51e1bc15bd7c3c781ae4e4f86cf76a96087602b3fa29d51358aca2a9d4eacafeccb86c7fa94377b2ccfc8a7cb873b7c61d05047c1fcc60137c7811aa8e34dcb89a8b5a21491a9b1c5dc2ef0c08df6617650238829119a81a811e3b83d49ad12dc2fafa6783ed50abb1072942db6ac446960773420301de80a6175d1d168}
\pessHexLine{5126f2564399413b43b8cf171d697ff20f804e86741b20673810308f0c4ffe74b531522d6a8988414c53a1055f41749148a97f469dac9db1f0b2e5cb2fe0ed1bb834a7273bfc9e7190f0177addec3938a2f9efd51fdc71bfe368863e15ce1067568b3c4e99c5eeac85728ee1ee876fdfe0366b2f2ee02a0f96bb9202ee600bddfca00a1e807a90ef3e18122bec012490b2515f9399094b4ee89156efa2c46ea7}
\pessHexLine{3d4748f2ccf2f517a0026adba07cf784c143d56dcf1b3e63938ec957bcc6ba3fb8bd99bc96b76600dce68c27981575b28baf65c013c81a7d27a7991661d3697668d89e1b0fdcfef7bb1e397e02d6203ddcaf01aaba7cf95bd40027cadba8ea0e5b9f0d6f7b4347a85966269437cf868e28ef92d7890445526aad24dec6cc7084befc5f087dfbc63e7683091d50ee11f0d23caccc698fbcd43521a3d0d1a137fc}
\pessHexLine{2969727490fa3e7ad2b3aab3341262c57905d5e413c6146fc5f21eb134f7a20ba0b3e0b454a3aa2e701c076fadcabab8c016390315115cfabe33c3677647161ef91441953e2cb7aa090b7cbb609064e8f74d33ed6fa8ba3307221a7e7401dd52f687120937332eb2efa879d3e30cfbccfb57ac2dc5198f78337c72f2b6576c6d600ba2a01ee5b62fdba6c49d904470179f3189998790e261a9c352e833d1686c}
\pessHexLine{146529c7100540abd5e8539e68900ae1d1b961c3b5be47b6be99afcc91c4826964a0b5bf00def2f60e5f6f34b71e78071ba15e4b3e1f63801440d0d921a6413644b42c3567117308526be70ef48c5e4ca4015193609b90666b2ee20a8906dd5d6377b7e4728870640d54c2178e09397252cd572fecc7ee84b44253f59f6b8765efa0eabb75ea847630bb2e12871e7b8beaf2d879eeef18adbcbfbac1699df3e1}
\pessHexLine{7bb0588d65e68ad95fd7e99a6e9f323e09b8277b47b03d40f59bde29395889eccfa99b4269606dedc8da25f39aa6f58f76944d6877287644cfb020610ed91cf8beb4b379768bacce6457ae6675deafce57ab3c6ad14032bf33f3a9944fe3063e845543e87a9c1918e91fa5664e8989caf16fcd31c4597f2cb038ed67a289b0ec473415ae30037b6e45ffe710f194e535c727c65873fde85bd3edf5a4f3f2c8be}
\pessHexLine{f04d245a6b14efc750dbc995bf7d8dfb7e95651af17f45fdd29e48b6ff67ea5f504b030414000000080000002100d45618c5de030000970700001e000000486973746f726963616c2f5265736964756550616464696e672e6c65616e7d55cb8adc4614ddeb2b6e1626d2d8a349bc6cd201e307043a61c05e0c0c635192aaa58aa5aa56a9d4a36618f0c20cf62e044296f62290e40bb24f3e20ffd05f92734b8f}
\pessHexLine{e9614c7ad12a55dd5be79e7bcfe956f5c65847a7cf5fbe8c9f0a6b774f8d95811a76bf17aeac541a3f134ec42f9476bb8d8c4fadc983e0e4f80b3a1579ae7441826a937795b0a474eb84ce245d2a5792d024ba5e554ad81da54af3e3d2d87c11b852ce39b2cf64db926ac94a279496391273925b897060ca425aca4c55a956194d1b6b7e94996b2915d99b988e4f022d6ad96e04503d8b53b191762c2d08cc46}
\pessHexLine{6aba25b6155689b4927475460b7a053e47d7743e52a3b30b3a7f26339573c8f306ef4190cb35bd913b0a0b249cd1fee667dabffb25a2b0a1163bc3badff8c37f7e255c45e1e3d76d14d1624905f59bf86b7a48cd11168fe3ada85052addcff6182343708e5d6135bbaba837e4d5733fa35856583e557f40d35115d094aefd5721d103e6129f848d0fec3274a513586b0f0dc0ae2eb042d0fde10b0f06902047c}
\pessHexLine{063fdfff8e63de798020e6978e6b904d7788cf4aa10b3906316f31d09e83792f1df784a3527292816e6c973963f1f6f75f3c766ba8ec7d01f692cecbfe628e262ac55662fd25ca3f04b8bd18d5fc205c0c1124955cbb2463515653baec055acadd0859ccb1ecf1d653887ef975c8b9b249cc3aa9bb2ac18a1f7c11a1d5c08da268a8b3855104195dede87c02e458683b6965b5f64917d4b56c13b02cec135b50}
\pessHexLine{88cc073c2cd403231dd3135aab1eba2f555152d319a7a476242a55e8763482b1aa8083aad9366b95c217e889d17264d476751cbcc254ad6cbbca3166a55034aca534cb48a16db0d07c179bb1f56eb3b2e9140407dc96433823abba1c77994eb395bcd52659c2142a532ed90049da2d4affac3d56b3414a5eae205196e3a0c6942fe680f76fa97fc456a1130869ffe1375a4dda1b7f1bc275a771bcfcd647f9d6}
\pessHexLine{6156ad7471a7d5d6a74c91b380ef864cf2aca41b7a12f65c6f74cf2a1c19a29cfdc73f5674cc7827cd232fa6cab1202ae9bf4791b45d8a1d4a28c13057fb8f7f32b7419de8382e7fd169b4dde8f8bb79001e1e28cc0989241b26368bc32b72dd3aec8ff59af51a3c28b45337916c1f3647ab19cb7c1e694cbc873529153228676f78b8e1baeca03bb73f08a12fbc8f60b4a9a2791a537b0ffcdf7ba787ab63df}
\pessHexLine{c2c8fbdf47fbfdd5ec6c2e862d83565e1c983b1f86e64f61262e97b71832a2e620309dc3bc476fadda4c12eb07c1995a16221840f7373f8d8a49542d0a3fd3ccd475e74d13168be5818ec27f6f164b26cfcb778be5c0feaebefcb83187326312831d4780da6883d687633878e291f8ac240a02890aefff6ffd07504b0304140000000800000021009f42a50f9c0700004f1300001c000000486973746f726963}
\pessHexLine{616c2f5265736964756551756572792e6c65616ecd58cb6edcc815ddf757dc2c0c930e455bde59e38e31b6147890f8215940000b1d824d5637e9265954f1a16e0d060890c140935536c92e18249820c91724eb7c4a7f49cead2ab2d90f8f13cc2612acee7a9dba751fe75439cd4ba96a7a9956b554691466fe85a8d2b811cf9b6821ea6a94ee4d789bb6b2fe3c8a4455bd0d53351a3d3cfa09d9554775a8e6a2}
\pessHexLine{a6308e15c6d362eed14d5a2724966154672baa134191544a44752a0b5261b12039e3ee515ad4622e54079149b9684a2ab3a6a290a6b22962119b0569a1712a11c9223e2a559a0b2ad92a0a950a573e1d3d1c15612eaa328c04bd3d7bf7ae3bd57923d46a244b51d0e018f4a2b7c8769ca6ba15aad5afa48a2bda71ca08db4b2572aab04b30853dce4d45b2a213fa251c45ebafffe09253528c0efdfdeab5782f}
\pessHexLine{9424279771c327c2f4d29dd0972d557acef75f8d083f0e8e75422dadbffd3306aedebf7a730a9c138cbb131723bc95d989c15b1aeff4000c5d2b6035c54c66310fa3013fcd151de35b58968882f3fe958c7d38fc4558d581b80ebaafe96c46beeffa79a93039095b412f19d2f9a2a87dac39bbf6f3260b3231abef93139d8c1d1cdccf4431af939f1e9ff059b5b12e25c2f59105814ae7494d4eacbb815921a1}
\pessHexLine{429205acb83291f6ac4fbcd761ed476c05b69850c3d9432f47a358cca80db3340e6b71d0cfe79d979dd6f812df96f8f62aac169ca170dc183ba7335afac7d6d8716f36adeffe8681c7dd80dc1a983559f60bb1b22e5ed23d6ca78f326eefd96f80463a145449a4e1924456092a64218ce54a84317d991b13bfea13219f1c3c4a1ab3e1675c2c5f20df97e8aad1f13c2d2ad724c814cd1728861ade392b2219e3}
\pessHexLine{d37fab44192a11631ee5581385a5a9144597b4a0030e3aa137a5aec0ce49c6470e9c34f5abf456acbffd9e51d8078cf4d4f49a93c652db92a14ae3749ed615adbff9fdbe5531ea33169d6d34d540fdca5bceaba640892e68130c83d74f6a34b2a502764e6d8fe4b4479184db8c0f6fdd7ec552af00f980ae04d6dffac77a4c89ba51a8d3a577eb3fe6e97d9c5c1f451203b1cb3183794ead3b2874e69fffc338}
\pessHexLine{6e27ba81564d814e9d78c634e3b829edc1b56393b4c807bdf447d7c7bdbdeae809494eeb10c75a7ff7f7951778c96afddd3f78cca4a10e011311dbc32c0406229c6343647d74c29a12c6abca2cadfbd6bfff498558a241e39f19b121c7423324b8ee0326bab4fee3bf2831f39989ec7a48d811bd2920298de67f9c8ac0fb290b8045eb72103c8be412aa45466331eb50a94060517da48c488cac80cda4028fff}
\pessHexLine{f5c993270f8f1f3d7a64650ee2150be84f2c0ad64308489901ca6819692dab7c7a2ee15f1645e49d828631569d6073ad8314e21f6315e2a6935a481f2b6b1121d185d1c14acfbb5442bc0acb4aab6297ce3325f3c0bae923cac5c992224f4e3fa16126e70e24fc874edaf6e8d8b940f3e7a80561363410a5e2e977bf21b5bebbbbf014aa01cec06c2ed2bcac5718bef05fdb06fa132ea9474f2fed7a7d9c0b9d}
\pessHexLine{fbd72cf383e477b655d2a98e3e40a2cc09abae066c5d329d193b20c37777bcde47ac548ab82cc4aaf2f458a3c71025a1cc16ad074a6a5cbf08ebcfa7d5d3c7bf3eed009b98b3e10721393f1e384334174aa8e207a7a0e1cb0717bad115a9838c4269fdc935698519e43817fe2ccd6aa1c899c1038aab80d9f09c4bac7ca0f44243902d775503f1e29ff5dd6f41083a2874e9ed7207ce90a204d59ee1ee9e675b}
\pessHexLine{f6ac0525ebe13db6318733673067eb59822d9cead67ec4b648041ce449fe932c2d93e8a00786a837b64fbb3053971f1b4e3169822a1e0cf5b432e8d3cc329732865bf5d93666c806f7978517250237c318d33f4d6b03e02192513ecf88a687deecd350f9ff20a79b9d1a8f6f5dbcc3fd4f6fc1d376d6e728648f15d64b70fcff0ee2bec68892b0980b735372340c8bb1490b406936c6a79eab2f9f689c5d232f}
\pessHexLine{f1395ef649c23f3684d6f1bc7213033ba50fe5de08d8df90dfae441c9a0952ad55189b17c1c6343c18642b98b30627d136ee0b0fcc777d80149539511f35f36ae182dcbace0c9d35a8b92b3d7df2cc38ace1a321921b9372303bb0ded5b16f59df4757c095ca377ad0c470084bcf32913fdb0d17fa5dffd8ddc0ea17006405e187a7b9a88cd90d4fa50b8816f5147d8a5ae7fbbea6d1802d727b0a344d8d6b9e}
\pessHexLine{212f8d4f063d71dae27111f0879c05402dc4dc3e2102e0aca894555aa76d0a01182ceb5f0e99b04f976ec4a88ce61806e64f3d8a070fa44c51a276925ba585b7f092854d6bbb9edd6808963d6417293183470e4e511ba86701a0fa806f11f247e8583b3d69f71f8266cec4d401c5fa0273d57afddb6cf219a91bbae2b6804807fc6732802c3ffab664c8a4f5e1f3b88db5a32dfa3930cba64a0276ef675d94da}
\pessHexLine{98df682630439bd5fdfd1dd48fd9811f9ac30db434f48fee813e24a55f35539b2a1f864b8cf80e9e103fa06687df165db91da01f0bcbbcb5a0f5effe6247390a55226ff6a0ee59778c7505752d7d1d63ef0dce104c2c9621aa64b13992be0ab3a3f71e2cb4b412bb65abcd133bdbb357766fa0a01e2253adf2dc17d79321f7ecdc0382c3728ffeee7723f2a3ce0fc9d4406a2bccbb9f613dd653ab765b7b3ace}
\pessHexLine{2056c1474262df6c41f739dcd41c97e3ae456a0bfc80cb76756863b965784f2f9a6c1e0d41986523dce00ffccfd27f00504b03041400000008000000210011014fc10e0a00006d1c00001d000000486973746f726963616c2f53696d706c6553616d706c65722e6c65616ead595b6fdbc8157ed7af387da36c99b194a6dd669b5ee4b51b23c9d68db608b081c31d91236bb024872287beb428d08762913ef502}
\pessHexLine{b46f8b7d29d0f61ff4f7f897f43b33c38b6cc9b17737012272e6cc3967cefd63329dd4a91c0c8a7a9eaa985456e8d2d07355195daa58a4e12b2610e581aeccc0ef8a34a557c22c53350fa7a25271f85a82d23e0e06bf782b2f0b5dc953f23c2b191ba5f3c1e0d1de0fe89754a9fc2c95940ba3ce25658e3dc9cb5856d55e25b22205010963645618d239cd552eca2baaea79250d7eb22a1c7cb69454caaa4e0d}
\pessHexLine{655254359ec9602d1355457a813d5397b94c98482535762f9459822ba52037642ef4a0940576656e04ab5785746c28d120cdb5c1b955ad4a4922275d8a180a2f7449f152c65fb27a660956f21c8743da7b34c84526ab42c4924e0e67b3f04414b29cc15aa99cf185643918e842e676f7a4d47a116eb6b03bfe9b5ae4a6ce0ead490e2f655c3bfbb52c1cd98128cbab035d7aa1073a830666aa2f6730e13aabdf}
\pessHexLine{e60aea67339d9e4397964ff8699d4928e1957c2d2b5d9710ba767666d70e5419d737b89e88249149a7608faf75aed7a8bbd8f3ab79a9ba036ef18584a3d29929eb183e938e4b15e327a1a93afb354c2960aa6a00ef47bab0073371f95ac69fc8023e7dfc647fffc6de73294a3397c25434c6eefe3a01e2cbc832accc552ac3a53897c72fa539a685482b3940dc956a5e1b496f530def902a4b99d4b19aa78868}
\pessHexLine{77af975a24b26caf11c6de366ef77359ead77291baa86f3607445b8c1d164b51c95f09037bd579c365862bc4cb1e9fb27d3ce4b0abb6d1c1e0589e2a530d06e7a254028ad3ef335ad153bafed33ffe406f3fb52ad2ea9433728f38959c2a34af9333a4d852a749452ec09178b9d31bb6a8f08f24955329f23339c2539cd609e743aef3425fc8d2261f92cb664551aa735c8b1313519a913568148b22d28b688e}
\pessHexLine{cb26142450eb081c33bafeeaeface09002b1b6f639f28356585e32edf5fb3faa118de9facfffa284d41076256cbdc2d6cc88b942e45f21c3160abe9debcb135d20b7acdb137a4693771933625bac2c0b5e702ca6ce3ebc3dc7e3d46f07d9ee7838a4a7962885710a7afa8c7c02ac7b3444398955c5b2a696dc7bc8ed72163045214ad1f36242022c9db4dbf42a2f6a73a2d3ab5c670a0e08ecc2ccba0137b97e}
\pessHexLine{ffef2d827e070f7b092bda85bd763710f9ca9981ccd306aba7cf60ea82d5b19ce97b526ac6c5b1179bdbefed283f20032e985f0d1ee810263e66e23e2fac7309a06509a7bb34f844c122f6d4aa1f04add0e6c439af0437ceb8b886d587e124446365f2f282de223ba2aa8ee3d38f4967f24cb472594766d4eacac96173c9a74884bfcb794b3f7da9cf989e0b7f5343ba5294eab349944ae6817f2d9b9b0c56df}
\pessHexLine{8ec1aab3d4b76350760c702b9c2fada53ed3064501ae4868990c9cb196af468809c70ac584b99c723de2939de104bbccd5e2372a31cb29f30b39bf328902df05f3f49697b89e24362fd8c1e3c94e70bcfb78ffb68b8b5273d109aedfff855076b8e058ad504a32478c91806b21051faa3eddc18fb7ded14aaef305eaef1d17eb53bd1617075a2e162a5648609b9e3db3f66c46945418481088a3e3519700b7c3}
\pessHexLine{515ff0c558350e59e742fc2c8cb3f8f8494b9ae15a4f69bcff6efcd14ef01dfc80dc7a377ed22b398ee5788255ef18deef7c03c5634494759d93de7ab0a164fdb39ae32a723fd03fb2b7f332f027823322ef45f60813b217e01fb4b4f69a4d699c4bc38d69aa756a0325e80f035d37b74321f8b4a56bdbbd2d3f94c16168d04e2b6bcf2ecbd5034416cbab8afb331fface92559ec84b5725f1605922395788f7}
\pessHexLine{c00d0e880b2e6ffd8a60c09d8ff0effd4e1428c4aecdd0f1eee4c7de0bf70bd192cfb6daf9227dbcfb649dc99d2c0cb368b46dcafccef1ee78fc0026766eb36e599fe07cdd5e51d04918762fd1b948154f34defc6efcd814b03fdadfff89dbb9998a41b5449e76ec77c7dd1526acbfd574488f87c356dd85ba9489cf8d1b1ddd0e66fc54b59359d7a18f3111f91cb023f2b07bc7cc8e5776263b85adea8c0299}
\pessHexLine{f212cd9eaebff98f931b8e47fe6132ba7330d8a280bd662bdebe59e1ae56f71408ee76ded01270b63713835366a916265cd57365a2987dd8d25f7ff35f37269fe84a59c4ea902ae3d00cf6d418915b10eb20ea1eb668a1e698861d38d4790c24541b3b8a2772e111adc377dbc65d3b8dc25db8a1236cfa8a971fb8d523a4b7c2a883a0310ab82f46077211b5be8f6e34835ac1a2ceb9e87981cf7e4693210ac1}
\pessHexLine{d0ddf10810f7e6cc7f56b3345033bcae80951954bbf1dfaea0c8c3244eb207f518fcf519aa3f02afea1f8b758ac8476dddf3a8dcc2f5918de31139fc2c90393cbc82442483b31a5d04684d8616a6587f12420f570240296503efe942970938f16946ecb5614240912f607cf905a96a20d214b34812d21b5d7e69099d4097aceed6a85315033d5ca881a84b8bd3afac231b1c136b60c2d844ce345be18a43193f}
\pessHexLine{dd8c31f8711f9b537e39e2b7b5a010369fede6f4a88323b47383ac8f4c6c72dff66fbb7fd84bfe0ce6e86636fbd545da849ba2f73865c756d9af878f1e4f7abd19a3d0df88072f774f60c005d97dda1e8f5b62913b10956d3f8675733a0c9defc20ba9ce965ce89086540e4922f569dfd911080384ecc7a90391e3c947b08cfd0855ad4ad318faeb21561f8a5ffa226c71f2321e0c5286b4dfb2026aa5e50876}
\pessHexLine{08eb4a605a5ca2f6733580ca2874cf10097d44b3dd91bcfb62730dbf5b99b60bc4a2f490db5c1532b4af01aba71a5923fb13f0ac3b7490d9f744575593d3deac68b1972b48ae3fb5f3ee769737333e8b76533d8eb53c8f366782d7628df4164cefcd72dbe0562c8a8ac9367c8ae0e8f7e511d6e63602409670bf995a7d9a79cbc643153a25fb57ce78c201e6e31ceae0d6b1e121d9aa89ea5897223d36d27d02}
\pessHexLine{3810dcdefcb48a3ae55bbc854b41a7401f2a16db86db60b2b391fdd05e391c6f1c036e73b98bc7a4c7c57f3ad8c0a77479fb80af0dc107c13b021176ec62983f283edd9003fea3312bed6a195bfd8728029b2dbfe372c9a30a3f35dcc575442f1c46cb53f63e7f51d6797a856066d78cbc7147ad794ed754e6fac460f21e7afbead583447754b8e045f3bc0e91060dcc612b04c107ece01a539f919be1220c37}
\pessHexLine{481458dc5e628d69d493c87f8aba5a5ada76c5dddee2895e8c20e7d0977379d644cb06bd7c56723f1aba219819fb73f462d88ab8e58b4b36bb87e5912dbfc17dbadeb0d751a2f62bd63d8ff63a45e485465ce8e442e592c7e09f47a3fbf2ba68d480e973fd412da296bee3d105dce821b7b01391957ab7443739b5e77cc4d91231418f8aca453aa2b694e28da7e82618aaeddfeb1cfbe480e744fb298c4b3837}
\pessHexLine{814614c621dbb1aefff93fd45a5cf388578f7c4bb9feeaaf5b18fb31f18d1d2aa2b8e1efda0f23309bfb2e7e54d5ca1ff9121cc955c47003bfdd91e6c34f3327d123729312d911e97b9a8cec54744ff7dd393a791bdde556777ee40b6b6342dbf41a0bbe1417911f7f5bc1a72ddc835d061271b8ed3fc1fe0f504b030414000000080000002100faad26fb4f0600008b0e00001d000000486973746f72696361}
\pessHexLine{6c2f536d616c6c4f726967696e616c2e6c65616ead574d8fdb4418befb57bcdc6c359bd272db36adfab16891802e4a1112d5624dec493caa3de39d19279b001212a86a3921a48a132a874ac0911377b8f323f24b7866c68ee3dd555509b2dac4998ff7f3799ff78da86aa52d1d0b639516192bc7d38a95e5342b78de943c8aae1fbc438f0b4e99aaea925b4e33d5c89ce707399f8b4c58aab59ab19928855d93}
\pessHexLine{b1ccf28a4b4b73a509021742b2922a05594c4715334fcdd88bcb214a574242afc8c81430e240f39259a124319993c69baaa854ea6953d30c5f6192c149a679a424277e5e97de00cd6da325d975cdfd4db7b964a5c89d459992f884d0311d5c8f24abb8a959c6e9e4683a0dae3e6aad8c54cd25990c1f39dd178b4735d70c413161e3442c95bd9765dc183a61d89b0a17902973ef9a1e7269f87d21c3c3bd7201}
\pessHexLine{e76d517dc85674d205c8b9fa4049ab55abcc19815d351f3f14993392e975142d99166c56728a578694a143fa105769fbddcb84e233cab1e09f9f7ccc3fe75ad1d969c46633cd97f4982de870429f4a4465fbfd4b1aa4721c72bc2648859428924abaa436d62b433a1149d3949662ebe47869e16c826f8f6a9f9af823e4f084094d7fff44dd33f6271151c56c5690bbbc82ef58f88ac6429694d2e40ec5335622}
\pessHexLine{873c7fcce10ce4e6c9b86235c5f346d2c69d28c5dc1e315dae9dd3718db7cd48f2056d92a493a5a97027d91ce00991a710a39ce2a1b3aba0e2e2f24958863cf7bab059ebf65231be89ff1b51c8d2839219e34a8384bc2a68b03f2e5c56f2ed8bd72b332eb95cd802aa7da574d942168185b80be35e7007d1bb14a53e9646553cc4b26e34f7d2fc523c6d2a1fe7386923255d09e01ce2eb8f0ddd740687a83930}
\pessHexLine{c1f2f8938649db54c00dcab69aaa72c9f578d100eadda550f530b575c0a72ee8d509e25401713d1e5da06a2d962003b205579a575842ce6ad42aaa2bde74a09e8a8584507e86854bae4fbc7b1bc4c7e7cbd7b4875eb03e065c45de703a83843780c795c46c0d116a66192a74fbeab7a21e1512fb23be7df5bbdfdfd39d1a9f377e862b1a248758862b33101c8a9e9eec949d3a31572d3b501fbb14e0720c0e5a}
\pessHexLine{e87b7ae198201fcfe1dd7132ba9b423534b0ba2e3d4d85237b4e61332b985c4042dc33c50788e302e931bce419828924b878049793438735bcbd4eae01296f75314469ffa2f37b454ff8a97b989751d4e510b0107381047e7919ef5f5fc07bac1a3b24119fc418d8dc38941cc2d58b400c201bafb85814b64537c424db17bfbcdba160fbfc5b3a5f8f5aaaeaafe35cc0cbf91a677e7d235a70a4c344d615379e}
\pessHexLine{1b395765ee0b9a596a0dc5ba41a3b1c325c9cf2d58cba5d85b55b0253a9273aa2fc6a1f7131f8f56ab7bcdd669e69a0183b076899fb36ca705f1ec80d5d63b007b1aa2689a19500489517f0d184d7b2c86f88c8e4f47fb85d7870bb607fc794fd2ce8f8c193459676a4b3b8e4e9c3bac3bd1a97b9f95868f7929aa3ea73158210dd94bfd42eaff3cc57be28679414341b76fddf1a606ce0a6a02bdb76a5aec0f}
\pessHexLine{b9cb67751f349782396379bb162aabcf59bf76c1cc54cd53d3d46e106a8f09d7a431d9a0a7165d7282e17e6d179b7db20dfaf3d0c877bb81c27aaf5aa8148e0137932220c207825163845cf40abb346f76df43e48711690d1f16524a850f04a6b7039a5aa6ad933cd718a89cb54ae75c030e6e2469d10d8f15d995a259a9b2a7c60f52cccd76e0159e47ddb0670b00ab409584290ee634be2fa221862bdde0b3}
\pessHexLine{1bf07c0780837cc94791ef2998b182ed23f25dd48cfcd555c1715243ab9f0669370d1ad78f8c17e315f949aea324e3829176e6bd451f8e0bd76bce6edffc02e3d5b56bca24ddc1c04f3b0f5d47126e223b3af7435f47209f79e0e0fbd9e1c4759e564a42d0da32584b551897e9c865f86aa20bfa6e82747f4eaebfe7af9b260c98479ec2b6cfbfa1627434e4c3c2b3216d9ffdd8c2a22544bac488c57fe5c3be}
\pessHexLine{f9dd4d473df9f71abc1b81467aeeec08139f7ffde91b49eb558a891d9d67e4d8ac7d3ebd85f2d1552a9b2a1cf76c3464d512130cacbb30c4b4bf4286613d262437647b97c604739c9375852197467537d57496457b1c344cd2ff384e8d83324a7b130bb50a84a9f686ee370df2494f2e628eb61ba6ea7636a3f89f3f0e27ee070178762cccd42102b5039937bc4fc441e384ee3ae966e2a01b8406696a70e5c6}
\pessHexLine{ee30280bc75caed4adae677846c7b830da3efb6118e8d3bd2e856c461cf9b9e2f7d7bf504b030414000000080000002100023717e355070000d31000001d000000486973746f726963616c2f536d616c6c5363686564756c652e6c65616e8d575f6fe3c6117fd7a7983e85cac93cc70dfae09e1a9cee7cb802b9c4895314c8c12596e4525c77c9a57749c932f2502041e0f4ad05dab7e28ab64053a0efed733e}
\pessHexLine{403f843e497fb34b4a96adf30587b3a4e5eccc6f667ef387aa6a8c6de9a572adb12a133a7e66eaccca569e5a5549371a3d3ef8097d514afaecf3a7cf5e1d14564a7295d0fa209785ca544bf2aa912c5bb7b4546d49a22655375d7ba0ea5c36127ff044c3c0c81494af44ae329a77d239e9209b93a0ac37494ec9858ce9a9d6e4ba8691c99c80ac69543da7328004285c6885aa71b511cad202f60b055131c7a9}
\pessHexLine{6ba9055e48ce552d345526efb4b0b4946a5eb62ea683c7a35ac0b74664924e4fcecee23376e82c2b2524e5c80034b90c1f39cdd4fc53b82760d88507a76a61daa7590607e854e0d94cd9b6ccc52afc3a5355a3e599e0bf969ecbdac919909e5a938a547118548610b7d6e8a0cf8b3cd573e06dcbea737921b356999a3eeb44dd76d5af6a55185b9d190d2f3d5aa83245fc5c79316157a3d1425825522d295a3a}
\pessHexLine{328e8ee963d8a1f5377f1a537449390efcf7d79fc82fa53574793e1a8934b57241ae29a59567ea5ad2f194962ed6b29eb7659c95c63849f92077ca8f77a91137c6688a6e6980f57c3cdc68ecbe2bf8105ab5abb7df5beeb95675ba558d66baedb9c9b05d57c50e27839640e815ebfadfdf2941043e6d7c58a32f5f999c2ec7137aa1ac6b9f5bb1a4e8b457147d787878f8feb2070482d30268738a4a281854e2}
\pessHexLine{e1250b1f4f4744eb9bafe96a352151b4c8bdcf3a8524e0d67250bbd18fa0846f657c84ff1fd0949ca9245440d33fa18f6ef32bf6d64f99e2416764a5537927811f5746a31a6132156acd679ff10a5b012d673c5f7ff78f4d3e617a36b000ec609f8778dc718bfda27405285ab61cb87bc9805159359c884f44db13256980ae44cc8854418de7e0e193191762edbd626527ac0c77d442fa823bb99259c7206217}
\pessHexLine{0217155ded73f50215032e3f7a64dcb8f780a6bfa0a3b1d7459b38fc3a9434487e3c4548862b639a31868de1860d57ea4ae65fa050f4d6ce1d4eb08d77b1624c27b1e95ac47cc01294e16ac1577d903edeb9be49faae227f5f5e89aca54c346836a1f681360aac0b39f75cfbd98790961a15192e14426918198d50500b81ce89401b2b2bce7fe24c57e7ef6241747d9fd21e51940abef8c3bfef80a06ba64ec4}
\pessHexLine{04db9ec1c66c1c87ce8ac2642a5f8fa7871b0e75756174cea8f0c3a182396a3ffc87e0af5ef56e277dab4710c33f000852b6d0fb386e11f0bdde6dfb1eadbffde3c3348785afe8f5b9cf5b1f4c3e498f8f53c787cc5cafe09ec32982c710f8ab1bdf4f01abebac7c4b02d23bed799b104c2e95a30dd36c7d7303cd741cf2c1b67601b84dc8b91609161ecc8b171a3282a1dc850103243cafbddbb5d2ec34cf55}
\pessHexLine{cb039a05fc039c384a595671097a4436133cbbd989b89255c23271d550ef805f0290baaff0cccb239381b57d4c933e42899689af198a63da958cf6883a09433964c7314002560448b081140ca11f98f4a3421fc2bbbef91d5d4ff6d1dd73e8c1e8ef21fc83e1553cf6a138f9b9a7f69ef8de09d46e6544dbe2be4b4855f2a276e017352c71bc7af05dad78c7a24a5ca9aaaba8dfd8266044d8915adbc9e1140b}
\pessHexLine{139f8d5ce7674fd1e9b0a5c574b2c09a2252b390e15289ee5b725963594345613474b6c6aee47731e5c2ccf46bd690979441cbb7f524f35b1ca6428b3a438796c80f37c829d3b66f49e525242e9f1cfde6ce50c0e51770ae2fa120eb975356a878393ab9f28bdabb060610b1a281143c34982dd3108261332496d91d677be811601c1dafbff9cbf8f14f7d75ae6ffe00929ddce5cd66e6478185f704d6dffdf5}
\pessHexLine{d0d3704f2f1eeea64324a78c2ed6667ef4e8889f06ada96f26134ce3d41fa6c073f47eefecad492fbc370f46a9972c5832c4f585e9b08fdb38355767e0d7bbe73709282905985466c2e641b45d3532f63f3de2b72898f0d9d1787a8f04c10dbc3b54cda07c58407638e03dfc652e85eeb7f358fa07bcbb24a6481a3597a606b1255c8c02bef59fff4be5e57803fa9527dbe193c0ba291b0acd080d2abc1641d4}
\pessHexLine{a4fee564fde6fbd9a444839a94b389369352addffceb1ea792523874506b31fa1387da0d2c43b7dac13ef63e0d160298f99ee52c6c52b7a932830354ce481bbc40116aadcc371a5a9ee87b98fa63a6fc863d4439c79e4c8d912e5ae0f287dbb3d7d036c9552b137989381510999d7b997e3df0ecf607dc3193708a37be842b397444afd4832e6ab63c0cd91d90093b1ba6ce16127e5874389e936fbeff289930}
\pessHexLine{47afa9be66423ed3c239ffd69bae9edd9e7d81cabc09410ab2d1d089efd8bb6699f178d2f38f5eefe4f67cf251829cf7cbcc1281685b5e9dd1d7b99157f2dcc70bf3e8f77f0b6d85731e86066e8471915299fa875b5a5d4cca8b092648cfa7cd20ae44c373b8970f29be786f47045c9d4b2f741166f9263470011453d8cef192b501deab79d9afee78e75bf22ce60f1be8807bb9ccc2e672f804251e61382ce9}
\pessHexLine{c2d369db923ee01a85cb7311fa348783b5f0b8f16178b9b5d6dbe27b98fabae0e2e2d28b6bf95e0805eb19490cc23dafefff07504b0304140000000800000021008be03a9d38050000810b000018000000486973746f726963616c2f54726164656f66662e6c65616e8556cf8fdb4414bee7af78dcec36f56e420fa8eaf263dbada84a61d554e250ed469378120fb567dcf178372e42e280aa72040137540e95}
\pessHexLine{00893b9cfba7e42fe17b33b6936c5338ecc67e6fdeafef7def8d55511aebe8f46432493e174e5dc863a5856d4e56725e3b65f4607070e33d0a427f6c4822cf49a485aa2a35cb2539c1ff6775ba94ae1a92d2e43249a5d25aa6943533ab522a4c2af364707221e1c5cacad4760e1b53eb9404fed8c2d4aeac1de5e2122716d292335e5e894292ecf249e8c6c160a021ab4a011f3ef353514afbd88a549ac56230}
\pessHexLine{30a5d454cdf19322f3e517500a676c15147784b5cd1d63254d90baca956bee211f8588bde0d49a85425577a5ae1891f0f049be3456b9acf84c5c065f0197476d41c75c4f457b71a44f3d125bb88ad9ccca0b7a28aaa71469ba45ebef7e8ee9d611dd554be58ecd8aa245ad690acd3d64a0e9e8431ac783412a1754d5b34a3afaba35fb86a2159ebc2b1d0703d647de909d0ea89525b55617098a73a8d70750ec}
\pessHexLine{78955c889c1f698410801df8146d98a9d25fc939d7b41510316a3df71db9dfaba38fdbc47c4c9a3508abb4b38656d450863751967943937ae69a522672e5204312782085c74cc04b56c0bba2f5cb975d9d2b5abff86957d48400642fe9497606d34a1525190def4fc291615771218b69287847c4400cc9d95a4e41c133120e91fb1c56ec7f9594167db6aed9cace476e7635f34ce8a5ec51bc4d63ef6eb55135}
\pessHexLine{57540c8d29e4526cd006b796204d3eadea62bbb5a267c0fac58f8125bbed862ba2fbdac9a5b44cecc93c93699dcba4f3f840367bc94402d01e797302b83f5c417dc8b195cfe3f5a6a1b55e983cfddf7897522d3327d349ddf108b6dcadb60528b2edca59cf8b2dd5dce8a525bbc87b0a299a6e776707ecb77b356ba67351c98ab2ada36037546ffe0e6409bcc15bf0f97ce7e061cbafd023c6a7b5797ec62bf1}
\pessHexLine{063dc66ad27ed2098a5c16523be127bd2ae55c895c3dc7fac10e9b85dd99f254577edb09dd704d0c5fbb379301bb933a2d0d14d876a5e1dc8d4d83710010824558952dcef092ca153166bc163b2261414fdb7dbcb559f6f22863e1fae5b7a48628f93608a1625f6d9495d0449e14432fa6eb34f2609f33e9a249ef37e3c711adbf7f4d137e7d86d7c9f94d2f189ff704cd41a9134635ecc7963ffd424c2cf8f9}
\pessHexLine{0e92b662bca22329d04d658caeb5c48dd078dc4668078e66654c13ca26a108ae6cd50ce9cd5f1475ac6e12cef537dabc8f81c0ef9db3b7c700063b9310831efb4e8daf9c02caadd393245c6e49180ae4025ac1843d1dc67df468ec6d7f8de980def7f055f57c2eabaa77d01f3d49be34f6a9bf70288a4687e7a3c3c3cef81a249abb35ea2f15af38ffe090758fa4c893ea196efd08dde98e1ca077f196fb09df}
\pessHexLine{aead7fb80fa6fafa68c46e62ea425e03d83b8a6e4b70b7d3ab84636ddfca7137cda561aacdccead494751e662805323ebba3767ea6e546a97977ce9c80ebf5ab3f2ab190438fd4902e010a9e39f7f5ab3fff836c18b5a93353fc20d47e827920301f7be90529b25efff20f65cfe27e2d298ea8341a8574f346c30e431aec36872c0f56f410e9ef7e3824def298b704e78406b63ddd74f0e6a1a7c5bbfbdbc14f}
\pessHexLine{d82162eea6f8f0e23d880b879722beab94960cda47d30e327edae0e2a183953680237c6145803029ea7c9a43e17f160ecaac5b14ef54a30361bfb69f000dcd44ea6dc2b6e7c641ea25369c416699463733198cbba39da12f8a4f71bf32ee178e77a3bdf59d92c598c59dfb54f8398e93aa298ac459a1ab6ee03319def7198ce34d1521930d5497dd007670b12014835b0ef438f32f4b7f930d064cb53d1fabff}
\pessHexLine{02504b03041400000008000000210038625d4918090000561800001f000000486973746f726963616c2f5472756e63617465644c6162656c732e6c65616ead58cd6edcc811becf53540ec19293116d2ff610c89e003692c081845d413662408a40f490cd61db249bcb2687928d058260613839250172cccd97e40572cfa3e8495255dd6c929ab16c2481610dd9d555fdd56f575195b56e5a78ae4cab1b958822}
\pessHexLine{3a533bdd9e8a8d2ccc42ed519fa9a6cd5371b3583c38fa093c855aabaaed959190e89d6cc4161f449174856895ae20d30db4b98465dbeb25b44d57254c30a033222c125dd68d3446a690aa8448a2b989e025f2145aa490218765487457b5208a026a4268405429bf26ba69a4ddb45aa82a29ba54555b68642d5be50f13f0463ac1b292cdf606944104a2754840246d270a6844aa3a73942ef814305dc9ecba92}
\pessHexLine{606a99a84c25b05184125455776d04470f169528a5a94522e1ec572f5e442fad9e327566d4b5acc024f893c233b5fdae4643a1411d8158ce1aadb3e897de0293c5df54addcca06ce04b24d9db34865668df4ee151cc3cb9b5a2e7f8077353edffef8b71f20e875931a7cfbb5aa8c6ce15508412bb6b8f00a6edfff9596a1c63565b7d03373c2f17a018e3bca54d1e2e101fa01ae61fd0b2009f8002a0ca34434}
\pessHexLine{a985914bb1bb999d2dd5366f07c97c1e12f03483e18131d2b53acbeceed01e6851465da576b353159deaf63f01665f3ae92a5c2cd075ba91a545106f3048d2ff1e07c240cdad328e73bacf6a0ccb81edf68f1f1da0e0f6c35f40adc003439d607383f20ab4fc067d84ef9f948bdb2869f874dc7be7943590f018ff7e20eaca83a613c0608e3263cc7018c7b8756e2e627166c6b88e0b19e30f33c360eb9ccd1d}
\pessHexLine{b85da52c63eb8ba8ac9116465f47850cef9ef745e7c43ac39f0d4562e089f41a93cb211ea4aef13ff27b085d41dc104561646eca72f438853e93fea7f0b73e776a7036593eda8ab6b06fd623834bc9e4022b42710397c471059da18a3340a6cdb1fc9e95e6e74c6d64c34532c88ed728d9ea1a98e3358b2764c7eb4902e082736d38684d59260bb5551b0c9b89963a49461d03ab14b263f5e2c27820f2cfa187}
\pessHexLine{13389d251f49f9dd10f9c47b0ec1cf97fdf22444d3fcd3452ecb7b6409a7e124f74cd7ecd4eeff0acb65e209be3e7c822882fc941f4fe991bc7acee187c7b0b997bde3c00312c130ac47e940c55b49081d3d2333164b3f5f92ec9a88352f7cbd3c1fc2c32e7c837a07de07a4a157c7810fe781c2b93f66feccae8e9c8ce4b9791d7d4bf47bcfc48db940e36fb65e942b8377cfe36dc9deb6bd739db8afd012bc}
\pessHexLine{b861adc2e589b3d38957d0d62d4e5abb6939448d2d4e0da685ab2fbe6270766fb651db08bc99836f85cd712c12f6276b11b475e304b407933830a783d30e814926604e3f0b26f1605cd20997d02e5c3c8c9c9d4988112d96b309ee862b1f192d3ff1db93cf6c27b572ef40a3deca49e5e4ca61529565b148535b48b0d7c26b91a220d8706226233635ad9abc1bcfe2701c1699dbd56087e09885dd7ef8c72810}
\pessHexLine{6efff41e8697d05ac6e6d6543656295de109b8933124b9a8b0f7dbda04f8992d00562e4a4a5cb380ae193216b0f3228d3dfead056389e41b2f6b333c2493f4025dcaadf0dcfd60ea3d23531084287e043966b33d022955412d9d6a7357d6f37e959b55be59e5c9aaaeaf5cafc57d1704bbb1b2ddfef8918ac6504b83bce62a55bbb2ba8b54492d7170d6a8523e17268fb0d9556927b987432478abd698e87193}
\pessHexLine{159382ca27c5b6e3fdc2e32070f0762c73b0b7f59cc741977c47377cf7d3a03e2671e1819a9508d3eef5851f39be54b41305330ea657d56bdae8fa746c575f53334e494b52c6e4c4e86b34d6dad7903f0651d76866941ec9ebf631a4947570491c571418b8435e63431e979a221fe5e4c371f2fb03ba5aed78e31aee537682a7ab325da4cea9bcd2f47039a40a4988f9ef15d33ce0919ae86adb4c54eb20eff8}
\pessHexLine{95a103f6ed51ab312429f52b5d55123b045a94a4945b88b9e6dcd5b58e2af95548162648b7efff8c5aafa6d96701a05ce5ad1d9323ae682c3b82a71995091a6a4c8ef3db5123dd38d64ad35297d30f33909b7d9676f859c273519658f98e4c9dcb462edca485ce299434508aeac65df6541eb106e07ce7a2d5ac40ee709ae973fcb3d1984993690fd307279d140802a1c271c972f110d78a662bed203524c038}
\pessHexLine{56bebb189bbba0a79bff14a75117ffd7c3eb33ad0b7c4fe7dd0391afb1f8565b8483ad9c71cfb853bf41da4614a24a64fa12cd8254a0fa848e710d6e30192cc714bc706dc46f45d161b9860bd7c27ce4f69214b1d9c279dadfed677cbecefa99737e1c904649ae356a9e72829f4ffa91fd1d4e2cd9688276aca17b1c38569c0e5c2e068edd684925ca8e9691a3043b52d29069ae098ec5d11fc0e1fa242a1ee7}
\pessHexLine{94637b3b3cd98514d59252983766e2154c176b64bf99fbf5357c49f59c1e403cdccabbc3c64a400203230b34944c5fe0ec80aa7561e8996d6feab8a7fe67116fbd08ebe9a33110de3a21873ac5c05f1c77cd89b56bdecf59c0d67f77bb495b24e97e1a6a2137d9eb7df7e17a5763641ff0a0ab296e4471eb8099a2dfaca8d04c6f9e18ffe535176494e81b436e1af76f5beedcee55d5aae3c26e10f79ccaf97e}
\pessHexLine{402d0fac91698769f5f307e1ad7f50c878034ce7b85af771dbebd5a094304627c360476d89ed105979df749c51dec2937b2279ee416b7b2a587e83edebf88648bbda49722f71b802fb6ec55e3dc6ba6814967bd592387b270dc3573cfb87d8b0c204f7349fcf21c7f9c6faf81ca5fdfb5feee20afc604d337721efa339b3e417eee2a18b2253b6ea5393a62a5bf92586d3ecba80b411682f785aa164644a540b}
\pessHexLine{df3c7cf8b0b78485e9329423f903e2235c7f807f1e41dde88dd8a802f5879ebab5365706c72359e201f4d96c8c7cf6d4ec4e21c1b10b9b7152bdfc565e48bcbd31ce83add6e9a1a9b59f17715f91b985441e3b920c9f8f082e761b7f0f2d66dac8193a7c3a8db206332f98af1989d7664016a06e95848e916a83ad76c15673ee31e808c381539a77f0e81ad8a3877d879a8b59e6d576bbd526e8f96dd4e91322}
\pessHexLine{66bdd801ddd88e6b6b4f9663cd514f3e59c1e53edf959f84f8dbd8f1c4940c3070f639265f58a49f3a7c9e71281a53a73339e3f7cb54ef281f52b573f93e69f5024c1622e0fc75fb87dfa371c3a8ac6dbb37cc0a7b15718ec6c7628c0d177dcdfc04581756fb54df248607a994d79564aa8b1b57dcf7232b1ecc6b75434e9bb7b12f680795a6de74ac38e16001af3fb574073f78ff07504b0304140000000800}
\pessHexLine{000021005109777ba2060000b310000024000000486973746f726963616c2f57696e646f77436170706564436f7665726167652e6c65616e8d57cd6edb4610bef329a6372aa195b847a50a901f073914881bb9f5c1508535b9323725970c7769c94d03046d11a4b7b6688f452e05da02b906bde701f2107a927eb34b51d48fed0ab045eeeccecf3733dfac545e1695a5c7cad8a252b1c8fac74a27c5ec2b91a9}
\pessHexLine{44589904caef383c188dfa0fa536f25e7686ad36cd8f442983e0d6de273452799d59a165511b8a8b7359893349d3a2c24b2a2ba92da5229b52259df0a24f47a9242b4e3349a7b5ca125919cac54560525149aa045cc8b534864ea59d49a9f9f8b934a434155a525289599f9ee8ec824c1dc7d8a8cefdaaa1624a3695c12c2da0dc489910ab4450b294f8a7ad376ea4a8e2944492546c47e938ab1358b0ad637c}
\pessHexLine{64dea7bd5b8116b934a588a547c123f44094a54c1e34c10605b493c3e7be6a1ed680da58fa5ccc36569eca6732b6aad83c3c127999297de62d1c4255b59122faa216dad6f961254b5109a7a359bac767a7c86b77f1b148442eaa644be3d3263dddb591c3e981aae25ad9aee048c5df486bbc1213e32ba1fbeaec093608d4920982444e017386a8e8c58806747451ca97f87ea1f16ff1e3ef2f69f1fa5772e08c}
\pessHexLine{48bb9747c0ce3f8d02a2ef684237693f221b91a2e15d16f76361384dfd7d0aa7b5a667bcde58b1fd4fe9598f541094953a07349ccda29239892c9be4ca9809974bd79b30455403d8679b875551f63aee852c6afc0bf5cdfd5e8f06708b285cbc79058f06ce5f2789e8c33b625de1d21752d8be78fd1b04bcce0e2fdefc45dd933a6a846127000523433abd80a1b8d0c656750c38f1f6e15f94a4ad0a4a9d0f72}
\pessHexLine{2e7062f1f6ef946e478c84432825d5e718176ffff1472a7f86f745a8740b01005a2958419a12cb193de30bd1a7f64126d05e6086e05c54ca754607bf139cb7178cd0984e1eca1815891d07cff1be9d851c9a26281eae4770c38be36d35c7630a4b2c737f1cf7283cc0f37127392b1ba8f6840ec64d46ca3e2ba7031ae251ce4b46d3d5c78c5151534866ec87a67d929991747b0573ada74596b049af841f180a}
\pessHexLine{f02113a0cbc35945fb78824639b734c3e3e9c56489dbc069ffec0e0a116c4927e99869718f1e0995d5201f5b78528403cad0aca8122632a1bbac04d241f84c5e1c9c71bcd3e286ca5dc132eaedaadab0a9dab644591f6f2f49f77c5c0e0fcb785c5d84ae728714eeef35a842dafb5ab778c1ebda3315e00545b94efd56a2ca86779d6d8fc212cf681dcfa8712c2a01cdc4a76aec54b8de0428e9524f26519f6b}
\pessHexLine{5da87b2eca3fd81724f5da38d653ee9456333a592fc471bbceae352e39a6f0925460b854e041cc258cb5d030f4ecc83ac6ddaab3cb10f8b3e168cb175d67433d18f23a1622dbdbf21cf968d5edb4fa886e5008430d0b99cb6a9d3fabcae548dcf64602bef0b95be3cb28f5396c8071ac34bef6c4a3715b0b13c6b6057005774729ee0f5dc52c5dbcfe7983304a0faee112f6f0995ee4f6c405069dccd1479d94}
\pessHexLine{4dd51c1431b80cb0e1b53da276b7c660998b70c3bf094d7a7d7391e76d0cce8548a55159cc9a8a0ad6d850ce71f3321326d523dac18747e3abb9f1c851409721d7f87045818b373fd03c3aa039cd30967efa130bbf60a1dd08c9aa4ab8f1a614ced9000ccd9884d73bcf29daeaaeddbd85d9113ba726cef00e7e6e7c997aefbab58a4b162e79655b26852e1a899f6bb3e6cde09e639b6747d169b7038b532bd0}
\pessHexLine{791882f3289df308848db415b3830863e81df0f69bb29e62ffb8dd48ab2826bc0d9931d2f60dae6799441291e21c610d86ed3c9ee26bd65b57403e72051dd8b13235bee3c370934417553ed1750ef81b2bb9cc27b556e7485437d04e98ed44774ed5385f682dcf36cd2557da6b3235f41136b84f9d4e175eb934e07c99fa49f7a5e671705ad43a2137e9400784fbeb99d2227313cf50cd30b9fbb5c17dfaaa79}
\pessHexLine{c75ce2cfa02976b5c48e59e81b61e744f4f3f0e37b5fc010e08acacfe0e479b4bf07812f4bdf08ac6ededef4f6f7c2c62e6e4998db47035671e3e37bcc433e75ed984559a3f5c0244eef1693acfaedac2892ad59375cd3b1ad2268a8ee546c9fa510c3c069b5fe220a1d4ed38ad7d695ad153e1f1c2fd5a735cb36086b2d741ff57c9b3a37425e6ab4b2ca4dcb3083ff4fc59b1072125c3656ace15808a3c8f7}
\pessHexLine{6dc320e05ff4a7ff9adac5f7af82667c75474d678cdc690e2e6f314d2f2d4fe11799e09f6774c2c5346f91b28545c133bbd47d8b7167daf6e57e5c3284190c3b4dd482e71ad423335f41955e07cf87776d96b9222fadd715429c62815fd288ef04a513755c744378b9c02a1ce744daf08496cf79508f97adccb17659bf031f09eb08364edd9d697259b3b0e7dc000d9c4180db30ff5df14bfb3f504b03041400}
\pessHexLine{0000080000002100631e93da64080000b716000024000000486973746f726963616c2f57696e646f7743617070656448616c66546573742e6c65616ea558516fdcc6117ebf5f317a2a695374aca42f4a95c2722d2880131b968b001104628fdcbb5b9be49e7649dd5d52bf05869ba7b468fb56a4280ab405fa03fadc9f72bfa4dfec923cf2eea4aaad054b47eeceeccc3733dfcc9e2ae6da5474ae6ca58d4a45}
\pessHexLine{1e7fa5ca4c2f9e8af95c66af642e2aa5cb91ba73db4b75a3abd1e8d1e101bd9e492a75a9ca3732add48d3c9c897c4295b415e9922aac5a51483232ab5399d142aae9acb224ca8ca078aa4a91138b8c16da64f456aeb06629d5c5dc486b6576588971cef2a9be916615d3a9ae6678ac6a53425f21ec5bca6125c48ca471adf26a3431baa0420a5be358d8624a615694e1b4cac6f4842642e558b0a928494130cf}
\pessHexLine{f54266311d3e1a9530d6ce452ae9e5b38b8b81d3e7b0f235fc1ae9b92ce97c35362a7bb69469cd80d1d35c58cb403dd570046e0102fa852cad3c55a5fff0249fc2e56a563c170bea1e9ec2556d9543dd69fe4267752ecca911653ae3ad7d232ed4b4b4b4130bda1b44a7cea6f893d1a99abe984b23104e3b1a21620c71edc1b51c3aecbf1146b917c1c2d2313d07acb4feeef72105d778749f2ebf945f4ba3e9}
\pessHexLine{fa8ac37fe8c2dfc531d5723251a99265451c4e1f930250406faebe81193857d2027e53da024622cb5cacad8b4026277d45960285c3cf00e2c2c6b92ca7d52cc48baf0113c1ac9311512e2b12f8c83b2afdc418b18a0b31a7605243ca9b4e279fc1ad632f16869012972abe11f9d54f82f18a2c129e2ec555381ae942553d3f4995a3b95137f082d3591b59f4ed4be4f52d160e9c00a0d7a4e884a18da7b05775}
\pessHexLine{3e846cf978058bbc117d39a0cc78e8ba822024be40badbe1315fa9aa047a7c82032358fff8378e5cac2767a5874079e74985f1e330728b5e3ee13deb1fff1edd2973b4570648b5b0b089c83fb9bc8063c1928de2625e58e71a80b1b28aeb52ddc41394a734fe8437dba0f1894b0ec9e51b179883de112df256e6485624d2b7858feb3b18d9708a5757d0fafd6f9bb49d0cde9d6a9dc3226044aeba5f1aad27f1}
\pessHexLine{e76525a7d2c4ade68bbaa0600346a33cecbf9b8427eb0fbf2115919a105c67ebba9d7894b995f45117564053bb02831d9cfa78f52bfa86b30b0efb98df69ce9513b0759a4281723099055d76f624bc146d3ddea93152b308b8c4b62e128e8b13b9da45db4826d46c3ba6b4952bf788e4897bec20d1e34a400069b7b4d10cd9c42b4b2c640e0f5de6bc6b2a4b30161307955c67c79b134e4a1215cd68fdfd9fb9}
\pessHexLine{70ea31a8aac4270666fdfe871963269722453ea6ba9c9a2766ba65b55c5643eb977deb51a2cf72591c24e066ac90f303bf957d5e856118576067eb3269931709d7f5d2eec95a571c49d723f9c0ba742981e8b42f83ae849ac26992a742a22c69459c3733818db7328e87dcb3da01b86635786e35365ace21a068fde103f5cec541ebf7bf2385d7fdb72b1606d87ff8277d3e99c466923b3d5dace8b2dd1d35d5}
\pessHexLine{5ec822f1c5de7fc3b91655a69609faff1547f0dc294a05d89f297ccb859f7dfa59b336c6da6a678d0d48d0be99cde773d871518fabd55cc608ee88d5e6a9d7083012f62168339a5d0d63bb2a0a6700fe25ed9e3bf2455e87fdedab36a77b5a57bbd1c75083d8672a851fdb958435df1b962795aea02dd8691be120336076174917c7193f76b4d874977b132c6d510984a33e462e489c797539d1b91bd01a9959}
\pessHexLine{f4a5a86244a7027b388ef22168c2cdd4e290249f2d3e8f15255d9feb5266d84d41432d70b05165c95c28734bf70b3889ddaebdb82d5ab60fb881e2dd020d90d6bffe53ffc5116ae0af9b38f4b79eec7b7b34843fe732ea8567207f7bebf3cdf50d3764af0f6c557dba8d0c745db50799db0f3abacf4147f738c8c8892a25d3320b8367207d0ec882dc958a673d0a36943ae42c9447b3c58461f4f304bcde244b}
\pessHexLine{af04a2fee73c321ba63e8f8ffcb82379020b341c7e31777d33d88e3c97ce2b9818b41b365310aff11c0427b49f023d50cd1063e43cc7d489f20c8e1e740a1f029d7881795cb2cd6eb27d2545369ce1dcecca1797de444be3c175648c1143e256e16e24dd38eb6e43c7b4b92cdc6136cfb29223b56fa28f0dfbbc9be93cf6c9786e74eaee4c7860043924c1c73d273f41e3c2b50ab7828c2eafe8db6e047f31e7}
\pessHexLine{e1917edadbfb3168807b341f9eba591e1b06cadeed321d90c69d02ae06ce65675bdcbc3c719538afed8cddbebf6f9d82368e5dfd7162f13951076ceb5de245060b0d36cd92cb761053c73556d74025a8071335f01b230b8ee95fff08eaf83198a3dee68bba4f13580d3bced98120f613220556e3465c87271f0d5cd918e6cb81a102b5cedd453cc14f702bd3f9aee42a7ee80017f07d0df73af686c613711387}
\pessHexLine{246c2cf1cceca9b62600b541b3ff8dc006c37d434f6bc206b7c7c7ebeffe183efa0444fd97dd8b73cca32a3bb727c576d18cf65db3e30659a767d3b8f67a0e3eccb063bce266066e3b806b9d04bbdc9fd064b7b23df02d6c5f0995b28b72a95d6cc1ba4110f427053f15847de2952dbdee6e5c21073cd7a842eed4f24326887ef11e3dec3e3f088429ce608a36bd49e13ab660b7077d4c5ecf146820b6e00bd9}
\pessHexLine{a3e2875b3c1a6eb2806d49c6aeb086948001e8eda92f38672fbf7551ef42f8bfd220cbcdee9273e7ed97756df6ec3f379e965d498771aaf93b1224ea0084a6d3fa26cbbb23342bb7f7aab1d1dc42aaad19992e9dfbfb186cd1a1277b4cdf6ae46c9ad159738e6666a75f5a3175eafe7bca6fd4be1b6dae0d43ab3ce16e6cbaa511357a426e3c6c54e25c6c8641d1dc221c9b738422193502113647cefe98cf70}
\pessHexLine{43a7c8b284efcf9b09146faea8b6aa9ce246d1e51fae1cdaacf666e0057fc7e70cdea53dfe92efb4ce300ac76355dd521a0d5d1662895fee9ced8df7299e9dfefc7f17c0fe20b5a9e3bfdaeca78d6b2c43236e6902de4bd07fc75dbb69e0f527ddcf398f611c250e5702d793289709404b8c6b8571ece62d88f2ff3bbe73fd37504b0304140000000800000021007e7f20b1da0400006d0a0000220000004869}
\pessHexLine{73746f726963616c2f57696e646f7743617070656448616c7665732e6c65616e9d56c16e1c4510bdcf5714b799c4bbc611cac192416bc79641c136ec7a911239abde99de9d4e66bac73d3dde5d59484820041c91224e28170ef0011177b8e723fc25bcea999d8cb14d005b5ef75457bfae7a55f566555e18ebe85095ce58158bacff85d28959ec89a290c99eb99056cc65106cf6dea3032913129ae0200b890f}
\pessHexLine{edb21559ac85c38e13d34cd2b45259222d3943a5caabcc092d4d55526c52697122006059594946934b25b985a1546417b2ecd3be88535a189b90e6ab8c06fc54e228a2c0732eec5c699165ab3ef536032d725916229674b23f1c5e8bfbd003060651d223a94bb9ab9ac5209b234f97e62351c8bf9986222f32a5e7742b051eec04a76cbd3d16994a7ce29f5542bb2a3f0113c20aa79059631a30e00cb4768d87}
\pessHexLine{22114825b981f8b9f499aebab6a114364ef7948d2be5ba1b2315bf90aec9b18cf12fa15d353f86834029cb202865ccd70617c22a5f9acb219dd29806b44da35521bfa4a7074a3bac6878464f1fc918f9c06fff1ccf9d53e734c589ab6f5ee2c0917c22ada1f3b3b7674f3beb31d64746cbbc702bffb0de187437061df430933307f853bafaf6477af2a949e83ca2d0aa79cae6f175b3ce5ad75de5c632a6295b}
\pessHexLine{6debd95a3b37583e34ec00f9e5c07f1e17be32a77ca57da7db380a8244ced0f2221938ba1cb54c86562cde797c14d1a55e53199668f19201b81187a4a380f01372146dbe020fa09034fdf9130d22dade21be08673314976a08d1df8ac8e2df031ed31eed5b6b2ca9d28f57795e099e9d43954d25065d1b9b9399f93d11bb4a64ed6422ada6ff8446531f8c0231174a978e5422e187299d51d169f20586a6bec4}
\pessHexLine{37294fee8b7a20ad2ca5ab87d4e8d8e445558b0393277d78771311eafb5b1172975956bb70dae026938e1c33f0e0fd7bbc09afc60abd80f9a29d47df527507a161d01d6153307482bf2c7a6bb18d0550b9284bf4a39ab9c70cc0e91e98ca2ae9011a6a7097f38542a994465e14b22306bd732df0a1285eab6e04139143763d8fe1793d645a3b5e61914132195d39058070b0bdc33de079a9fbc063d4c5fec460}
\pessHexLine{c2501533155395294c178a5be610c986683173acc6acb45c02b40bb4374117e93e8db87650d160a696ad803b2e03a42f5370868acbba2558c95c9548c697283c40db1c99015f6d988d9579db5293b8514f6485623e46ef0e7960a953dcf0cd6bbffcb9198094770e2aedc5abffb17ece3276213d45f04eededdb35f13544ecc1bffb8a961bb4d503fed5f7bf50d1af0b3caba097b4f3211cbe561bbe271a155a}
\pessHexLine{46a4764a934bacd648f63f205946aa8b780d8ab63dd8562f0c1b3decc7d07f3adde6acef5fb38da37b6f5e3fab6b8dbbd6adc64561f68a663c3a11388ea0aef58dc6477288ca79ba39f2706bf3e107fed66730793d99ae70479c018edffecd44a5aad1e41f5e36c25a2bdb8935051f1a56795f662aaf49e22896ff82d3db3cefe00cc0a94055f1366b0bc0fc238935fb1ce3d2a750a30293c3c2a41ef3237a20}
\pessHexLine{b66b98a98152c1136331e1ef172588e4f335cf282bee81af5db46f2c5f8d4959e51b47c2e1a17413912467249c0783338fc8ca3ff49d151a11715c93dc684313fffbd184f3001ede988ee6c624edb1dbbe47f4798c26d0dd9b75c44ca41ce01fbf37704bcfbc993a08345dbdfa556d3cdf48af5efdc649f2451432170aa7977527cb25d49e3d43b846def7ffe0d97fc20bf09d90ffeefc3ef617504b03041400}
\pessHexLine{0000080000002100858ca13f2b0500002a0d000022000000486973746f726963616c2f57696e646f774361707065644c6f6f6b75702e6c65616eb5564f8fd34614bffb533c4e8d4bf0528e2bd20a517a296c91402a1242d6241ec7136c8f99996c92054eadaae55aa9bdd20352db4fd09efb51f249fa7b33636f92d516a844b4d2da6fdedfdf7bbf37564da78da387f71e3dcaeeeaa61333f7400abb34b2b8b7}
\pessHexLine{96b3a553ba4dd465a587467646cfa4b5aa9d27c9d18d6b74879c34ad301baa65e9c889692d69265a9ae9d609d5124ca470b2c08355c552da8c6d84994b47560a33aba895b2b0896e2559a78d57eda02de1c0a9533926d5ceea658198b4aa644b85b20e22d8ab790bf5953685a54a9c4a922f96a24e9ecb0dc23caee05034924ab586d654719a3762cc5aeb0e26965ca52ca1aa4e1ab721dd9245d550f795c0cb}
\pessHexLine{8da3a485138bfa6500e37bd5167a7557749d2cee6bfd7cd925b06ee91b0e1304f4c83bf95acd184a844d92cea853e08078123536b1f61ca9d2cb133aa6ed8fbfbca651c0ef18be5a3aa1ed4f3f43fe2e65b907ecd8bf2684dfa8d680bc0d96d098ea655be0add6d721debe797702a1ea5d459b322a8d220a215c741e1d7a47698622e57a6235f053294c82aa9af4994c68ba8153a82d7d91de76c9834127c265}
\pessHexLine{d619ddcef3e13887c65cb6d2885a9db112a2ad94abe0e21555de585534f9d2e739dde43361257acaf5e16c72d3cbfff90b2d6f3a7a1ad21f57ed33128e7c555ec1ac86b3423999cb17b951f3cad125cdc23bd26dbdd997dbae562e57a51dc43e4d0c16d5ae4f42ae41061a61c4e7e68e99476c46df755c69c69801be45304fd3cc6e9a267346b4166efcdbbe23149ed388512bd4695ebbdccaba4447318e8d9c}
\pessHexLine{8bd43f1672a60a99a650cd77f23d70726173a176d5e8cd40ea5a42fe01f31749714c0f74ab1d53d56bfeffc95c1c4c66ad57d27825282cb253514369098ab1d0bfdf0ef6103367fa815cc481c4887a47dbf31f488d3f76c03fed38fbcdd48ff2f6cd6f3743b8d0a9f7ceedc1b8fa57b48d1a550c8d82bfeddb3f024047b7c6bdefeddb3f0f86faaa5986753e3665dd5be0c0676d1b51d7a107b77dc08853f831}
\pessHexLine{4fb1e68db84653510c626f899dcc76937e9fee2acc2ad1cee308711d6879ec26b3ce5b0eba916b983a66862e7318fa09d8fefa77500527623974c185914722fd385a85218c35efe150f304310cc8f6f6e253c0b01840609caf80019d4361b9689de2357208843f04440cd61cf3eed234d9c9a5d69f0d343cba75fd8b9e699c5e28f010c54b1b855d5c8892a45f29fb3736bd7c82408f379dfcfc754fd7273bdb}
\pessHexLine{646d21b88f5b9c9ef01b9fe27f033fc7b4de9e9fafed0e9d37e34bb76956875b963d8f10b81346fa1736f4f1d6696036d039ffdd1f6d265e3eb48e2904bcf97ddf433c2bf9c437e45b88f9082f4944b2c116dc5d86e5ce44284c82c64a59c04d2077b8cb787a0d331b0d4297f1e7c958c957953cb858c2acf0b781edcbca8cac31fa9e0135f6c260c2aba392bc25f4d47f7081ca8b71b500933929463903b260}
\pessHexLine{3f5307cf1d8dfa00d8aecd10202a41c1109ed38883d54b33ebaf04409015c289ccaa3319b78e1f215e39e16a86ca3802fa2c6c138f9870610ccae8f0a21bc32dca926ab157881a57cac54a0e6fad327421b69b6e1e24b733b82162b867781d9c49a3b9057958019c771a12848e91a5424711bcf7f7543d1b7f958f773ed8ca0f89aa28e49e0c441fed7c21f6233cb88a1752d6880e3c9b509ec46ba1d2ab0fb2}
\pessHexLine{ecafb2d2e88643f34860a35fc5d1dcfa6bf93d4cf50ca187a19f85a7e9fe5ddf93b7c2ffffa2293b7221c5357f4efad42717df91fb3d1fcb17b1ebf19b0aa83075d83e0e29f15d6b97532c9175d2afac9d1e8d0eb99b9243bbf2c3162589040c577dd8ff0b504b03041400000008000000210031c87a75a30700008a12000021000000486973746f726963616c2f57696e646f774361707065645069766f742e}
\pessHexLine{6c65616ebd58cb6e1cc715ddcf57dcacd22d37870f6423266383a22c58886c13a010032698464d770dbbac7e4d55f53c2879652fec0f08b20a9c8516f617649ffc09bf24e75655f7cc904343ce2220487577dd7beb3ecfa992aada465bfa4c19db68958972fc95aaf366792eda56e69f897221cd483d10fabcc9bb52e8675ad459f14a2c47a3c383dfd1cbda58515b25ac245be0574c4b4959b3905adc4892ab}
\pessHexLine{566a55c9dad252d9020b75a625648d920b9953cb8b2619654dd56a690c7f528bc652ae32ab9a5a688565a8692ddd071279ee040d893aa7ca3b45a59a5933a683c3512d60b01599a48b4f2f2f7742bb60cba3a695b55bbbd04d331bbfacadbc917aebcbf37eeb353d97b591cf54ed1fceca1be4c216d5a5a8da52d537c1169b3dcb3278451bddaf1a9d1b3a1f1c0f0217020979a6b42d72b1a607397506b77d3e}
\pessHexLine{ef33b9a7464ef8b212657999151296e46894cb19bd916b8a96864ee915ca4777dfff2da6688e57ffb4c2137b474b13e3f16b3841589d9091257c95f96557618d56e385284723319d6ab9a04b692d42360f2de7bd659878a1b4b1cfb5585274c13672acffe1e8e8e8c9d2bff5d6ce7c15f7199b6fcc8d08066b161a9bae3a9c7f741cd37ffeee431e2c6c9ba79c8e201ef61ad5e8363456e79b925353b2678f06}
\pessHexLine{1015fc98dffdf81e3b96b2beb10567e8152b0df1fb8d10eb740dff4a695ff2cb7968ec0bd7d063ec2cabd6a20e5f083bce8aa631326d1b4305fc228c85c82ccd38594ee1d54ec25abd3775aeb6c2b8d23d8861b5c6fbe7c2bcb9104ab3d35fb66e5ca24da5399d6a865d2debaed6e3e310e364889647b826d35492ee7efa99451216bffbe91792a591c461793ff4fe440ec5bbfa427e2d7543f36b8a6ef1f15e}
\pessHexLine{fa223d741e5e54ce3dd9579425f8f329fca547e240daa9e5bcdf220a6e53ffa970dffa044282975b8d41d1761d8f6b99dec2a9a16c149c8c1c8c746eebd6d516d173e1aaae4c831245d33521313722c636c8c8e356aeae7fdd4a2e3395cb1d33f4c27554a74a0ed259a07ce864847112e48c4bf07b1766a439f48fe64f903f9f8653ce3dfebce7268bb414390c7b7bd1064301223b8312c32a9b38f146c2f309}
\pessHexLine{3fc7e3297087a2d076c8ff6804cc5e04b86fb4ac00d506a5cd6cca9c618ce2597bbbd31adfd2dbd018df52d4d56ade49bcbee86ae70e20f81b766c212962e882ea3c8e5df1df0a9a86be866621f02c1e342dcf2d4b4d1fae382351cdbb89bb1fff3985a8644fee219d98dcfb30e5097a21b8e5fb412f04fc2bf0b97791ab2b9242a08693ed6fd3a498f2c040116c77a3cff40d45b3aea65b9f029a7cec4722b4}
\pessHexLine{7f4c723e40025c8d76b5b6d09a351d28c743160b240a3c7c40afc1bdc5ba6d5014a30c3533385cce4885d42a40915c6565978338c1bce0362974b98680a73f2d4be18a31fad4adced40a5c0cbabb51355a62c91ec02ecc6b3943d9a1209874901c121b5adfe271eebe91b004c86077f87080159577f2f766d8d6f1b63f1a604ca762aa4a76156aa514689ea74f9f1e1e1f1d1d3b6aef1bae12da7bf5a100b407}
\pessHexLine{d67d677c602fdee74caf0cdf306aff889d8304eb1431bd38e401cc8f2bc1f4e42b8fcaddfdf09d4a1c6e7a80c3d7610b5ac5a4260e77571b6ec94a58e0b35798fdf4b7138def5acd8a0fd6fbe5e60d0f8f28710691f96b8964b28313b63cb80267049fb90a65f709bb0a3ab1778e23385e3d2bc3171717e7c0bd1335532b40eb98950203344d6a99c87918996dd3a9693a800ff60c8a7e46dc5c8e65a92a147c}
\pessHexLine{0ff6f4a32108b0005fe47cc804788037195a0dca590a546c5ccf7ba07413c60f5bf8bb1a4884c3e28cb9f4d11ed2f69fb9ea2dd3110ffbbd925568e1143fef3e1e572c1303762d4e80c691835ed2d566bbeb3f86a0efd9c8a4e203284a1b90f2575421f31b2c9b6e365399e2133bfa2665eb38730229a0d5bbc99d9d564dddb83852fac48961a6316fb714f2293943dab7cdf0c98f3a23e73449937be57fc70b}
\pessHexLine{2a41bd3d2ffefb5fa8e5ac29c39de0cfd2018343cbffb517380f4e13eee769c610233dd960b3c0af8f1c847953d74453d7952091c339fd893667d37ec84a346e976569334be1819bcb5c2df09cf23f40d4c252b4b5054bf5bb846ab227fb0e458ef691246c9d383790a844791de0b2aaddb90d9ac927a9cf61f0997156b2d3db90134e0f11acc513b335eb98f642d4b874449139ed696a573ac8714fb1002fa6}
\pessHexLine{b5b0e7c868e2ce3c482fae6a1cf2b593cd0dca023240275d01041338e917d88477ef7ae3af70d53ea55957967f116527ef0de7048ef131c73b4dcef6d5209c6c653731deecd6f6ce78c2b411d820ad5579cdbdd5430dfb84e72dcd2b7f024ab606c813ef65e72f76dbf4058264adaec4d558363811660df326466ac01a1c69192799a477b88d63f83ff25a8626b2c385cb291f1f44b874d9752bc799e0ab46cf}
\pessHexLine{7b8eec9e44278eefdccb5fbd3a1c08ed10edde935fe3b23bb6f8e3ee37dbe4484ed37364d00da8691932dd2dd9df78515095e3b8998fcf03846c02f047dc338cd3865663b2f1e314cafcb54be69179783be1a3fb0fdfd12e5d9bfd743d500b6be15e9a2eddc57f375aded6e72a8a4e368786b83fe221e4307a1ed618a6ea4657690d04c2d0fa741ff8d4d3643816c528fb0694c3a928f88be6086db08ab750fc}
\pessHexLine{4330dc520fd71cde86aebf4954320bb0e3cfb71b29ef38842248c583d8682401968ffc57cc7f01504b030414000000080000002100142de1ef020c00006e24000024000000486973746f726963616c2f57696e646f7743617070656452656c6174696f6e2e6c65616ebd5acb6ee4c615ddf32b2a3b52a2387a04c1a41539188d6d2480ed71466318b0a021aac96ab1d424abcd22a5961f40801886bd0b020459}
\pessHexLine{05ce22401c209bacb277f6f9087d49cead2abefaa1916782c018ab55cffb3cf7dc6ac962a1aa9afd4aea5a5532e179f4b12c5375f3942f16227d21747ddaa497a2f6a45df8e13b6767d193fc128bebac78aa30aa652d55e9798ff67ec29eb0a96aca54a47ba2aa54c5b4e05592b1193e7256aaf233512956a8b4c93926e565295256899cd309117b91092f8524b2bc6ca4ce30674fbf162c51aa4a65c96bc12a}
\pessHexLine{5e5e0acdd4b5c0a179ce20ca256672d68aa223ef1d4cde32dd2489d07ad66051532f9a9a490d39165c564ccd98582e7299c81a32ab5cf092155ccfd90d2ed211db7be495bc107ac11361b51e1ae6b993d9530b51b2e1cc1994d2a3911799c489e3215ec1a66c8ba9cd994f7955dd3e55956064649ed4a76a790679e1abdb6925d3779622694804f634e75a93eb9e7636d2ec6d516a712a4bfba173d87bfcc61e}
\pessHexLine{bfc985ec370d2feba6f8a894705871a67258d12ed7097ea4ec545e3e5b888a2356b4e7c19f097637359fe602ae4e8c45ae7925cdc0e705fb944dd8dd577ffc929d7f203e21d77f7ac17c8ec1772159c1eebefe03fbe47d95b24f038f4fa795b866efc3059af985dd18b0c9c960ed29fcc4fefd27f3d3f3523163d73c9729f3e15d6cb07b0b6c621f566a81bd1e6339ecfcc41da3451d35a5bc8e6632af113dfe}
\pessHexLine{ac29d9153b79cb9e7015440781db72fae02d87b4e5c9ddb77f396577dffc8dd5aa462872f6e4a4fd746a459d4991230cfc79ab7ec0fc253ebf8de825e732bfe2a95cb279400a3cc7357eaf106992a83c878d0722dc7df7bd9f8a44a682f9572773dcff3d5b46b009bb3a390cc26e0ac2cd8d70ede47e10843891b1f3a8123c0dddffc99bbc129b3edc2058567e5cdc7df7f7c0f35481981cf85796dea292d794}
\pessHexLine{a9752610c085533d76ce7a80018c6c7e26c9abd8d50898d1c87e52dbcce15865e770228749ac71e76c19447603dc37bdc5391ac0c5d9b95919da65a1b36488c00f4b7179c11a0dc8594fe3081654295d8e8319c4b19eb4a3634d26ecd9c2e490bfc99f14bcc6a3eda2d6b3a4e917048cc2f9933e86e7bd81cdbc568580007685f9655de170345457802ddabee60b277c6cad347286ba5f0b2869fdd2ea3f67ca}
\pessHexLine{5d7ea2a2822f6c641a39d7e50bac4758c2358137fbc5f15bac9ae5db054c94ae7fac7c2bb2d11177dffef5f14eb17bd005442bc00dd06f64fd24a3c2c20eb0233e66b0f2251f5bdf689f7154a38c4e735164048d73d1e6650b6e6485374fd0374fd1164c86e049c67a3c0012f28bd5fe31d9eb9859c96c1eba99914b9d65e3572d28761e335eb3ccacb326054fd8033e0b129a9c0e3b96ba46e1612eb767952a}
\pessHexLine{cc842ca9645742cbb481cb78495c418bea9a32329725b885a713d4ed5a11c3b09bf02101fde86a1a8547e276d33c9cbd575345669aaaa929f494d400fa66314ee9b67c00f70b4d1e7f0fdc2452b377cb81e9e48c91677174c9f699c83509774596f3cdbe4837c51e00243cd84718fe7c3360b6b16f84889d1dc6f0e25b0109f8a283010cbab4229863e7664d682743232d6e8f49e20bcfcb1538026e236383d3}
\pessHexLine{803565f5073047b1a86f572eeb879fd3aa3ec9980f8c14e6d381b310629c589d5d1833bfa36c5813b3d880101998c341e35b7a0ab38e8b03eb93869df26e50d841432e7be1f8f8f65ed63a3a208788685129628404de1d5260a1418820c0b400db49d9f905fb3c6969d5b385717e1d1d8695a839e20ef42f219648c366eb97eb30067563473a475a5b0825631857da25278b4667e4e2872ae40fea607b88c38b}
\pessHexLine{0780b02b8bc885fc969d4396b073456b0227fb68c299ae9d1a066b382a2b21a98388ebc29a78b87828f97975ddb7363c98dc7df5e7e0d14f01336b243772d47fcdd29d01aa1ba379ab0c491cbb4d1798164b50ee0d9cbd3b38eefe73cca053961aa0b1a6cd909cfa539ee2f71ffed19297665b544437c2669fa9404d70b2bf457a121832c2994e8d85e9d548b83e1ab6dbd3779204ec97711b34712b1de61b06}
\pessHexLine{9171852c6b20d6123fcda4136355041081d80a1e132e74fb94a902dbabafc22ac26ad3447475b71ad5dd4b85660136401e56525c8bd8197b98301b7304e72c5d15b29e753a98133b7c7a1733e8543f7f0effbcb85d881d342ee88f8a3351c88a18e2f30b6a4da654524d2ad5b2106e1386770f0c18ecf7b1402ea235ab58de39fa6355cd4fad0e7e2f001aa748cbcfc40eaa1b884531a156c8447b1700af0182}
\pessHexLine{437b782d913109b129c96f3ac9c426acec7e5a0ae06f6e6523a33c55a9116075075a92376f9b2e4548cb3ed2fcd2a8b606c1c31a7818b2ed683ca469ebd0d6abf6ca8a409580a48a61a9f6540ad889a189ce3d74cb071ccca014e081f142ddd8d44359ee7994d9cad3b45d5c34392db63f664872173c019def52ab5d87910ba251d88e99a69ca93ca5d81ae3f8108ffb74ecd5efd48e0b552a52c9ebb99b6fe9}
\pessHexLine{491f69bbbeef8fc27b5b48ee5a5b9981c071429363b8060ee6c4e275069bd81b76ef3b75b7b53bced99e0e3603184bc745ccaebe386625b821a74ad0cea5e94560935cdf08b180f7881b31df25247567f7711183460804a0546f4d5e83a5fa332e73941be6ffe79f93939ebc60b189e2c8b028b37f3e996092aa7297fc7063ae6e28f2ac58731d0cca080dc55d199beb15a983718929043d99ccefbef9864e31}
\pessHexLine{29f9ffa9af56744ec2af9658404263e01c9303c097f966bca73e009cfa4a3399b5a84f59606e181091d66c83e28785b6b018ce0b5bc4745884e820bbd0d5d46b7e01ee8b6c34eb7ff8972b047e474eba2edfb4cfa576535ac744eee399ac60fd280a56f643587beee66d1aa002a4a17dabbe754461ddb313f482bf6dc221473041bac1d8f770847bcd6f6b72c3d0e96eb23145776bdf63d3a7771e9ad371afe1}
\pessHexLine{216b2eb209e267c45162929e6c61a24f66ab86721574839d6ca00ead322ca8731de5a2bcacb39d7b6a6bb0a1b83ec072d9710f9dfbfd11c815fcbe13f723c706a2b79a6f539deaccd717aa966b524d71d55dd6b7810193b82db2c67674a87df37255c1f8c6e4853586498d904a0bc5291520f30b01750ca40cf10f4b8aa27d15cb6cc7fe0c55ef2653f4d04b2d376cc3aba944c457b7ccc6a08e987d765ff09a}
\pessHexLine{7222c99b1429695b7cb84dcdbc6923f3940ea5c15c9a41d7b10f5ef875d7945720af0fe913bb10f08da233593e37be295ed1d31da1da6cecea8a2ffb203439d8f5720fe5f2243abf3f4b8730b04174c7bbbdfe1595a21a7c599657f4d67e2d0c50fcee093d56bbb7ea3637c2fb5fa4d7309e2170d93d283fd2a6cb133525c3d10bc03c5c86404ef3dc049e665d1acbd98c760186875277ddd5b8c46db2c0dc8d}
\pessHexLine{11a277e388f395960bd2991c9874820e61c0375e0e768b1f0b030fa1a4f745d08359e8f6e8edf9a73fc042cee2c01ba739f40eb130b4b483ce36594dc94c5dd80800da0b46793f4877ca3c585c55b70f6c88da76281179ded977d792f1f597914a29da625f6529ee4677153b03566ddc608c68069fbd3ef3d6229f6da5deae9569efd8c2bee9888e56d32fb6de77e1bc7274d53e88411847d9878aba17e660dc}
\pessHexLine{2cdaaf1bb7758b67346b62c6662ff077259c2d13dc60cdff79e73805dfa253b6347e5691d5ce6f6b4ab45da7dd36ee388d479d8be8d6376881dadc33d77886c5ad2e31535d87046bc596fdf4cf1b4b7aec8748268efd627252b82facde280c069412784a8750de9aab42bac9bca3ae1048172c9b08e48814fd4fe2e661a4c86a30687e9c94b1792858e3406efd06eed36db3feef93638d245ac107e0dfabfb9a}
\pessHexLine{aade1b3683973f7fe8874df0dd61c39a4b6d4b5c74df4e213a6c20b826a2733971af5f97e054552d13f36713c49d462c608a1d48e45c0aeb180401ad59886a2fe3b9fb6ac3e36458f3f27ff8d23f38c81e1dee8326985142720e7eb1a4bfc620bbd140f7b50cfdf106a40559c769d78e9d75dfd6dd520f175b13fa59f7b5bd0553241001fcd1cbc3fd1d73eb8eb9768445864e648f7eb6df82836db4e0ce0c55}
\pessHexLine{fbd1913901fbebdd43d7db8c1a7fea4fdaefea1cd29b866bc28e8e766ab3d95dfb8acd903731e9113b997d7769d0d60d941757655c560fea8c95daed3fb11afbf4ffe0a5e34ba6a6d05e22d9f4b365de841286708f6ea7fd872f8f8edcfe4d750b01b822962d6703a9e26070683c10e4eeebdf3b192e8e3703d7962bd635b7064721438ad0bf7bfe5ae6bf504b030414000000080000002100d123233aaa0500}
\pessHexLine{00790f000021000000486973746f726963616c2f57696e646f774361707065645369676e732e6c65616eb557cb6edb4614ddf32b6e5625615ab1939d6c05109d062e8aa0055ca0400d43188923714472469a1959521f405f089c658bb6db144581a640f7ed3a9fa22fe99d0729ea956491c88045cde3dc3377ee393364e544480d9f7e7875d5ba10e5840c742216579382e980b9bea7446705ebb71e134d5a5f}
\pessHexLine{3c15692b218a0d82e0fef13d7822e480028189504cb35b0a032164ca38d1d8ca53a07c20527c2c0a103aa312141b7105fd25682a39914b48d98869d50a3ecb9802494b714b15e050d092dd3252c097540a50a298692638cc99ce80682885d220380545891c6430416c21118b9322589368c147daa01286516f49c152180a0944f69996267c29d2594124cc291b65c8038eef079c9454612aa8cbcbe78ca7627e}
\pessHexLine{4126139a5e19fa8198500e1744cae5859014b61367bbd500bf5248d8e813e446b4902ab82592917e41e1ab12a6d086d58fbf7e1304291d8224295b4098c3189b9f300e65e4faa1dd01368471273749e1700ab450141e06f80b6397ebcc6f4f3e85d5f33f3db0edea98b4cff85014a96b3e0365f8c2f9d92348e980a5d491d14263de4352a1c1ead9cf60761ea611849839e57a14d510ba7891815fddfd04e3d8}
\pessHexLine{d25dddddd9719633c1e896f58983277264661ec0cf1b8be840d800ad7270e2d010363a26903bd298878db9e1029f1f9be2c27d81d0e7c11175dc5b33ce6e5b4356602942389c71a4d97964c3acee5ec2a285f582bf1e44169fd3d13bc25f3dffdd44f8ab8e701205f576e23e18c1bc45720e1108003fe150cc507e6d53f333932a1babe3538f49439e76a0495b0e0be46416884f9699ab0002a1ef8e3a758b1f}
\pessHexLine{16b97a428c81e04acbd9002b1c7fbdfa1718d7a8583ab5f819c1d2ecd342f091a99a1c0bc363fa82546833708d6d37ebf15cb8a1cf2b4ecda1d8e686d2058ace8c0de91456bffd5785891c0d8b649d00c2a630ec5cf3f1e987d5b77f985a3a0a7de15641b76a377203aa226c7440a7c60c0fd4690d5e2d7e07a34aa7f9f497bd0151e8831479239c6fc645a9591f7d6f5cc7b38bcce638ccad26877314fe3a5d}
\pessHexLine{04ae6d61dcc04c313ec2511389be24f512f21aa4de8218971eab4ccc2bb4ce890112251d919b3589eda0e3f3877b42c6744fd03573e956d8888642d810dee9a60c6b26ee0cc8bec63f635d35e2f642689cc57a2e7ae5ac68d4d66543a06a56f6b07c47284fb5fafebb76a721dc08e4b0a864db33c275b5347602b3a1042f9670dd002369da4b19ca81f5e34633d3b447a71f544d252d7b26446cda513a98283c}
\pessHexLine{d12e2dee20237c4437650b473bea3b4209d765f7068f3cda51f33a9c9cc3b5b58a06057f44545e5135178ce3518bf92afbe6683587f1f1a5f35e7fca6fb85317927da7c41ec7c20dc100ab172f6b8bdcb3102f9fae6bacd4946c1c8a0f22f7bdd5eb114ea3d80bcc19d4f80cd2c62e3a99f823b1c786aa712cae5efcbd7668b7d85e668eb7b7b1e9bd8970269de5de12bb388e0b9d78db4b22eb69edda87bbb5}
\pessHexLine{ff269583551512fae4e78081a22d97af5de50d6618eea260e1ec3863f27e3cb1fb3a37acbd90e88f1b6eb8f6c2332f7bb78238cb6393c99b6a543dbfa0436d006c40b3b7758f34573fdf95d8ae0d440c1c9bc9b11dd7b494776728efc74eb6cc64cf26d7de90341ce56dfda45bc5312e42a775d80d0309f63ac7e55a4f43f30a91a2e28687e4d4ae58fd00fbc4144317af2fc9c6c5654330ab67bff86244883c}
\pessHexLine{36ff61ffe5293e785f3a7cdd91ce4ed0bfba7182074f4ca7c62fea0347d10991e67da8edc3bffa27b49a37bcacfa93ddd35f2026b907996ff2571d6a976cf69c2e3464ce45445fe3db8d899fc71946365855cc4d05aded26689ee4f56d2b31534d7d667d539e59e5c9b658b37ebc7eceab1556d46cf46679c54d9b24aecd10e0e66658cdae182c6975374cfc45a2ce014e38f3316a3e0bc3c198e7226ad18295}
\pessHexLine{f1ba11e17de3eb1926d0dd61886d960902d3694b2d4b8fb1b1c779bcb0590e36907b712ff6377762af77764840f10a7ee015f27f504b03041400000008000000210016809091880800002218000022000000486973746f726963616c2f57696e646f774361707065645461626c65732e6c65616edd58dd6e1bc715bedfa738bddb75289a1284a292a300922323051c5bb0dc0488202f86bb4372e2d91fceec92}
\pessHexLine{62d200411b046eaf8a0241af8adcf4a27d82deb76fc227e9776676974b51728d340dd0da92383b7be6fcff7c43959585a9e82365abc2a844e8e1a72a4f8be563519632bd508ba20a82877b3fa35f5949d50cbfcb824452d542535264a591d6ca944a26a471ad742a8d25611dad11609591cacbbaa2aa089262268dcc2b9a093d2123936221cd6a481722ddf04e53e649b61489b4345e51aaece785c2a93a5745}
\pessHexLine{3e205b307190d7d9581a2a26ed11502b2fd7d619ef63a90c59f585b443da7b18e422938e2d5d9c5f5e6e19fa528cb5b44151ca9c3e94b99567aa599cea291c53cdb2a762796be7a528257d5ca4b516e60cb62633d0781e7dde1f09bd806e3b7e25f7f73449d8dc0bf0329ee413a1552a2a997a5636c1474a676afa1c240261b241606552c1199ee2b116d672ec8285308a2da15093a1637a8ab0d2fa9bef220a}
\pessHexLine{534da9a13936ddf3d533f9993405cdaf03311e1bb9a04b29534bc727585495caa7967042d33fffb4d93060d1929f764ec791e6c19f98d3faf7df755bc6890d82544e481b89488738d248632d9d62507081ddcfe04d9a47586dd87734ccf8db3fd2f3922da7f0d3c2a4a4a380e8d73454b92645271fec7a796810b7462f3bdca705a9f688a1988fe4452ebd7ee647d7cff4f4db08ebe4bf4565ef37a87ce0540e}
\pessHexLine{7090ebadae5c7c59db5228c34919ce34144af5fa777fd1432df3693583ba338e7f6ab069ba4d2404d3efd8767c0295c650c3bdd6adc3661a7c26355290d5cc44d9bd76cacdd82b17a64887d96bb2511404a5510b242e175e6164465a4e2a3ef3e5299d41f8cb5529bfa2ab27a865ace8f47ab33ec3fa439920ef61ddf9dcbdeb3f9f5d4343a2b06c6c3885e879b33ec35a72489cfba150098b3c796b53e9ed10}
\pessHexLine{3d3be61bdd451445c30c35e4a92aa68211c3fde8a4f4fb92937cbc0253abb2928a5cafe80a5cdcdb012f900c15fa27aa76c042637953a244073b2d0427cae6259b9414f9d4d03e56902c6f2a121c89559c084ead19ac92d0fafd471f78c1573327cc9f8f71d882cb8edb8d9ace7e42bf9ffdd87e3f884ee6ff65bf5768d796cac6935ebeabcf5630d7ed3ffede8b0f1ee40d065f77c8bb9fe22050f844f797ed}
\pessHexLine{207a861acfca6a45e1d2de6ac29b067c4c1bb2b65782dcb797c6e89958485a8274f4fe6526b4be4c6612d3460e979ed4d1612c4e0a9dd26d8ac768184656f2c2288cbd6156eb4a955a25aa5a3da2b2b0aa520bac21464b4c676676381a8d1edc25a9d5a574ba38da67a2629e313821de98d29c3532a2654b9b38daa4405375b30a0d0e2a8fd07eee10106ddbb275ea96b63e0aebefff8a9fd180d5b07592383d}
\pessHexLine{e2f5f77f1bb8edb25b2558e1a717a5251af3bd21ea87c575f0a56dfaa397c894483a762497dcd236cd9526425b3980099ca9adccb6229bc488c7459da76f4d8b7036777e43168406631fdb6fbe5eacdfbc59da012d78db975853c0c34440c79d0442d767298d6eefed470fdc21579be1bd518e1e84bfb8f3c583835769742b2db59a546ef6f3226e9c00e2ab6b183322981136ce10545bc007e0bd34daaee41e}
\pessHexLine{001a3a7e03e75ecf2c46c56e3da364a7d2ef00e0c5b9d25baff9d959c9290187c75f00df5c93a8bcaa7865965de3737e8b4b34a2c1d6ce44e58336580982e59a45df8836edb58cf9c3b5daffc4a75e3720ec3d7a09e4da20eb4cdd54b5910c62d1d424405ecab0b9e452de03a8ded3622c35792ce050b7a5a902ca0c2c8ba20e6803305a66248d29180a731710b92c6a0bff33fa26266738bee750ba07ca6dda}
\pessHexLine{b66c620fefbf1cfb2cfd8ac29c21874760aefb9fa9ea1399d018599b9bf695d97ee547c3bb82154fad98fa499dbb5e30fc65fe397705645ff85aae207a0e0f86cabc85c6789a9ca4d65deb75bcf7f7c270bb8a1a4479bcfee6cfd17b77bc3211a279f0707f34da7734afc21ca5c5c5d654575801c53b90d462b30d3884dd0e30f191db53af2b4e1fa6ceb88d090487c3b1a147d03dc8c96d6277af72e6ba2eb0}
\pessHexLine{fff0e7875e5b6c6d6a18681319d005d8ddc4c4546208eefe471094f123104ec1a5e1c629cc63e3bc45cbbd2b8313b27ef35b35f83768bc33946e225227b6c864c3da75988cf964c24c558e92680ec18d50c7532533ee0850d019da87addebfe75cfc9923e5d25f7ffb870e91de02b95b98f6fc7a73cebb2944b57bc4c03d2d2f0cba0fae98c7f0ae73ed9e4f0aa7c7d1d1917b88288b86ee508fd1362cb91419}
\pessHexLine{e6483e75dac65991175e57ef64cb13470d668a27894b8e76f05dd699bff0742fdf2132a641fa6f8d4c7be9e812ef5d22d31c420da312ef8b4cebdd7b23d381d6ff83d0982e34bd568a611233f4b077608e3b9a0de38e133a78b541180e856cb5acb898c4b61e3b241fbe9056a5b57c2232a55743dfcd1d970db8dd26c964167bb2a8ef8ebb18f959c8dcfca87a9e230960d7d674f2d3883b1f6e222277dfc400}
\pessHexLine{930bb36abe016aecc8c46be9bea709faf308c34d96c2087779f67d705ae339afa4a41983c2250203aa622cc64a030bbad12e05bce8e3ba35ba103c294c0c9eb252ccd3fe0f8fafe3aeaadd1403e66a915d2bcf8b3b3a7239cfcef095f70ef3081cef9f483fdd3cf28585ad6e3675851d53780b88f4bf72f18a386bfca072a298f736d6ec15a0bb34e0860d76c572f3504cb0bceef02d87aef5b353bdf13ddf75}
\pessHexLine{7a7cb17bfd88d020a7a23d6af8a8f941479f3219b4627cc91fae2bae7ff3f53dddcd313f008ad42d83173f8c81e918f82b0a08c2031fa62ed70e5e75d9ddc22040209f3f8ecfa16fb56d483106844e9a4c6a46c101602fc76697014f940dae4663cb8b3c97d31661437bcdbd847b40f335c0e0c575e45e6cae875127ed8442af0e44b59640d246ee26fbdc08625ff13d120141939fdec9e77073b47712c3cbdf}
\pessHexLine{839738db7a78cbea1dbf7483b4ec450bd7cebbe23472ba834d237d87e0b0abf97d5031417e7cd2e4bfff77cb7125e778bb1704e8defc7bef77e2ff02504b030414000000080000002100fd431a5fe9080000511b000022000000486973746f726963616c2f57696e646f774361707065645461726765742e6c65616eb559df8fdbc6117ee75f317d09c8138fb60e6d1f2e5581de5d0a0775ecc497c2400e5762}
\pessHexLine{45aea4b5482ec55d9ea4fc000a3408d2b7a2401f0bbff421fdb7ee2fe9cceef28774d4594e631b8624eeeeecec37df7c334b8bbc94958667426959898465d16b51a4727dc9ca92a7cfa55cd6a5e73d39fd155c8b629ef153cdaa39d7a038ab9205c80218e462c3d3d38aa5620353b989e0bacc84d6381f98c6f1f542e2c254cc85f6a6b22e52566d21674bae80155bc8f84c43c5cb8a2b5e68a6c51d87b5d00b}
\pessHexLine{d00b8ecf57b5a8780a4bbe0551688ebbb262ced934e391f725ce6089ae5906855d98c8bcc4278d7f092bd04cada0563813342dc339b88d28c8bfb4465713a6b987f655049f6a053967aaa62d2b315fa067ac58825090f244a63c0d21435070b42ed17b9c848ff3a928781ac1e913af603957e80187cf3fb9bede01f34b839c274b5ec025abaaeda5ac385c5a872fe4c6a0d6fcbe128916b220a4ae78a1f88528}
\pessHexLine{ec973f64730c945ee4cfd9dadafaa26685ae73b7f09ae565c62b78b69d5622fd64c3939a0cc165c694a2005f4a59a502e142f8dd9ad7f8e4da00662d0e50c03c57097ea47021e62f4b5e31648cf2bc4216047a6db155dcf8ed29ae63599a9d73b67986c6f5943344f7eca9f9e331ad2b31ad35879b4ca25b202ac4bc4e045ab96d1c6bddbf20daa8682dabe5354e6e61fb9c7823138e472be61152a864157f8d}
\pessHexLine{f05c4aa5bd3b5609e3d53739ace01ceebfffd77770f3827fc52b09ab5bf0537cf847443687fb1ffe49c301f86ce7d9579fc914564167ca5fd0a2fb1ffffa261cdffffd3f29bcc135a25913786c3aadf81d310dce27e01fe327a4484d01e3201a37cbaf68f11e35226508e226833fdd122745cadb4d2b8e9872cc02df65e979e33f9af300b3a1d4c4ec57c8d93be4887f65ad0580b3ea8c55b455b2c030607211}
\pessHexLine{dbc9d0b499636d7a1ea62512376f778b150567604fbfc21faf4c12a5e67ce06ff0c9150901ee0469803e01228a0f5bd7edf19cad6aa264ce6183fe77ce46772cabf1214c9a6988d5748bb6321226fae5a6ba47cb2d3d9bd5056430f9fde1b3aa88a4e84f28341979668506fc6b14489e760919652625c86c1f1eff110cc9cb5315194121fb551004118a466a01685d53915519f0b310e7e009edf94947173857}
\pessHexLine{4e49b8e0feed4f593823d4439c7ffff6bf74be9726db8cd598af625a188bd92cca4bb374c1105c4e1377a5d6456fef3031fa6336685752fef4009a0c1c8a8c1f002116c51b5206b2d441ab9a503a6b3852ade146452c4d8599bc0955c40b63c12193e13e1b22fe6ddf4eebd7a8efd0247616f92a54f53446b33156848467b70334261543ba0c65cf3e6f91b3420f71d21d04f96a227bffe3dfa00e0f90dbef56}
\pessHexLine{db2322cfa333cbf8fa03719a969a7a4bdaa47afb8edda0ad79fba3670d0df45ceff2003f87a8d058212222f0c843033e5f211d5177fc7e8883486df33cd258681520aec11ed1e5328c1dc7f7ba04222d79f06981e547352263ced77bde05368a7a79fd585a3b814e11f983c83ed81859b1b48804368819a5ad5c3a0edefff08fc78a412c6b8dc686e4fdb6b57384eb4729d26e0083417f31d4ddc626f8d90289}
\pessHexLine{0819711dc4e4a9a5a81d7a463f323c0b360895de4667d1f863409b73d62c5e202548e78919cec2c67e3a3b4aa052dd98f1508583b52fb48c0cc9966963d46d631e2d89b4f36e343ee9ed04bf3321b2fbd0d9f024c648280b1ee775167e8d1d0131f4f663e01bea1f37ed594cca39e0319f319d3f4845a02f0fabc21d25b753bed4f2e22e74739d52b8706196f42b008d113875319359ea4cb8a998789c4a8449}
\pessHexLine{14031ccdb4e7c68c8bc36a9661c2795dd373f30281ca4b04c3efd77354d194cfa0a41e66a0e5702569778de9aa5ee1d1fc66b4a7ab949edf0276949cce8dbed0d7f0265a63c7cb6fc9271a37e7ae7086c1c9a816f5e85dc7f499ebe0dbf6d195d5e6b983b26ad7cfa551ab5e8f6c13150fe63235aa5ccfd4e6e783cec878610b8115ffb73fa15dfb2034632871091f8de8a9f96a406eea10a118db32325080e4}
\pessHexLine{01389b4ae3975d23e9564b579526d25002dbb1a13214b49526610aaf04d2dcbd76e2807418c0dde4ab2cb22ddcd0dee191d8db230e72b5e1e01161404dc7eb42322897d8bce0df8e9a788fa1338e9f9ef8f9681cfce56cf41bf7f5c4ef45314a996691125f734ce7f9190e8fc67bd1498689fe338363ace115a275d24e7867389c16d1ed231ef564763f40567693f7c80b7bc07e72581bc72647b3fe50861893}
\pessHexLine{d05e8a8e4dd3a097544d53fefe365cf2c501d6be62ae1706fad81825517c2e947623315d7c8bb44f49ff05d3d4b2a0665299205851825dcf62067140d54902716099e75e401cb88991e8ac6a5e6d7bd1b137f0ee20ce0221b8481f907c407f882068db378623171b84e021fd70f920f347e3dfdaccc042447d09a2003716876f9226fe2f4bf533aeb667a18d3e8a10a3b7257407c502decfcc93434e05df7589}
\pessHexLine{e8daa4a172e3ef23e60e1bb93513e341cecae76cdd4c365fa9d252da1c9048628f50d7985c88db7094287d77533f68c84ec625197f5c863b1d3657206335ecb671d1705de2ce800b7333f4289bdca4dbde85f0e14ba0289539c608039b9a776383227b807f0e6480a3316dcf6dd6f08d76d2d366fabbd67ff411e8aae6c1a44be60b29b388215c344087dd2b56ae08f1de3590921771fc052f7ffef8fcfefb7f}
\pessHexLine{074f7e8d42f3e0d55dd4eef70ed236e87437a2da5efddb2bd1fef57507a60ddda89a16d112c4893532c6f94000a1e421380748e3e6ed3689ae9536be60dbdcf48ca47df49acebe6eb36af7be5201230be091b976f2ceb785feea7c82914cf7eb92e5ea68b702071d29c8423c3df07aeb11c1c15c5a5ed865060b63d7b061e75e6fa2db7af38b9405bd570cc8e28cac3da801cd85bfd3613d50081aa7a415fd0f}
\pessHexLine{1391c617b309fc59b1b95185ffbfe43c5e6df45e8d719a38c5c60bddb055b41749c2a08de18103ba8459b7ab8e0c93dd980c0f297b67ce9263d646cddf652e36bec67bbf6b57778a4cb3534a4abdb799ad2febde79f7da8876d7007b02132bdcadbb623a5e9281decbd3073bec3e6a6cef9dabd9a1974956117cff7d393032711bede2149cd3bb7e134ca78dd4c261c7ada9bb0bfb3fbaab3181e6797804fa77}
\pessHexLine{f0bf77fe07504b03041400000008000000210001736b8eae0700000815000026000000486973746f726963616c2f57696e646f77436170706564546573744275646765742e6c65616ead58dd6ee3c615bed7539c5e9594b88a257bdd858b4551bb0e1214bb75ad040b24f0122372240d4c72e8e1c8b61cf4ae08dabba2402f83dc0448fb04bdefa3f849fa9de190a224afd6d816bbb0a49973bef3ff43aabcd4}
\pessHexLine{c6d217aab2daa84464c377aa48f5dd99284b997eb55026ad7a6a3f913073697bbdcf5efc82be2ed44c9b9c8cacf4d224b2223d23bb905408ab6e25fdf1f2b7676fc83a0eaaa430c9827441569a4298556f21b2d98b3b0d99433ad576e158739d2e3345a248ddcf44cbd94c254a16b6a25cac2895a5c41dc3e03a636cd3839e7355888c545159512472482f3eeb1522975529124917e793c9a615b2b2a7cb942d}
\pessHexLine{d1c0a3eedd44cd8b8a761d43bb6ea0339d43803dd5f79332531eecf7b04f66136b96895d1a49132ba60ab7ab0ba3672a930dd7f9bd4c9656e9e2542f0be0fbe377f0c88591295c6fe565e3da1afa4c18b33ad300fd6235352a6d217abd54cee84ea570e3779774425fad4ad9ff137d0bd07c2273655431a7cb2b0a729ae2fa32a493d77474d8cf0747fde960343e7000374b69569f43096d9e0fd323cae08b07}
\pessHexLine{46ac35c0250ec7fd600cfce370e0bf1d868397e3fec32018bd3ca84f8ec2c1e1019f1e8d5fbdea3fbc3f1c8c0e8efa0f4e17ab72f909aa8c0f809d0f46e17b2f75140e8e8ffa5dcbc030002551306a69072ffdd79669143a35a6ca7e8a166c380c3d6eed6453c7bf3a7ed50f5a1f85ef0f9d884466d933657425040e7a1c3a65074eebe3da86c1d81b3318f57ab7c2283145da7d97d30d001efffc0f60bf95df}
\pessHexLine{48a3e906a802879fab021a3d7eff77fae68d4ee926a4e0ba390e7b623a35f296528eb011a9baa7ebe64cf1190a43f259a6934e1112aa7261dfea42e6a55d01adfd1a5cf20d051e0bc23c4248236fdee38fff7c808235614c41a92be59a0a68628a1f7ffc57af571a758b1ae14e8092c8a9520f32966c638092a320656201707c86c354583164127a4d65c66da12670d76cc57405b9c94214735cf96244219646}
\pessHexLine{a3fe2ac46058e29730f29db28b335db15efc6f140e476bf4d73150cc9d8bde071162bdb4e5b201807953ee6c894a651879bedfa9840b1b8db2614a2397b413746799ee5ec72c3dcae4cc7e5900bb8a3359cced227a2bec305f66319c7fb5ebb369dd7b4e1c3497b16557ecb8cf5ddb8e0f1ffffa135588b6e4b4f9cbcfddbb61a6e76347809ce44bc7ec0a70c2acc1cdc96b4eb08ef74710cb0c4d69dc78219e}
\pessHexLine{1743e27ae284ede1ddacf02d041c2379d0bbf721ac4bbde56fd2421516d562f14d4fad4055203fd9d568c8691447a52e9de72f7489cc642e9c2c33c121aa5018440b81dcadd023bb9e82d0a9bebf6849bd56600f9a5c1638186672688d009297d1e0c1d14ccc03a11914ed447051400ec47ac67f4b7d274d9d6bd58347838e61ab5a2eb2cc496e0315cf8ccee3b521b1cb951dcf6d94e6fa0744e1273220f4be}
\pessHexLine{747180070048012765665dcac695cc3079d8ca569b53f8e95312c6858bd20a3b0c56846c45df3a82ab5f93cee55c6c840fd1ae22ab926b692b1fb47a723f3d9e87f50213331bfbb4dc8edaa61fbc96b503ca75c88c9c65327145f6d66d4913077b591f73dc4cfbf5fc96d79ec6edbe67769dd0faab4eef3da035c1a97a1edcf4d0430d91363e7b62ce3d04e690db9b9ca942b213f7e4a92b0d2461741afd26c6}
\pessHexLine{7f6ed944fff9f766789aca8e3ae5db09d716795bc6515bab2d3156d21784e5e99a4a643a16d344a6d81fb14d6135b432e29d51de42082ddc6abb8a903d7eeb04d21293ab69b43d67ab75539337d142e34ae7aae215b7207891aee5aa725b66d348795de1b9e3f6c293768cd68d35f0db6fdb537773a5e60c876c81cb38c7c8bc4167136a32bdef7bef09a679883f3fac2718f653b86add07ee1ac038d730040d}
\pessHexLine{804f7c1a340308b5dab272dc135159447c9897a6f791b9f04443cce6e889375514fbbaf24346ac3b217bba6e5d7b8664c23376431c8dfc70ed0cb5e8f1fbbf75b2f08a8475f0ad28de079e35ceb744854337c57c1c822716cbb00983ebf840f3e9cfe37c9ee8626eda92ba598ac22ef3a6ae5877d4153e2848309520efa66a3566654edc879b581b6a71d7dbbbb63ed1043d124aa5d6aa6dfaacfd1f50c92768}
\pessHexLine{55dd89eeb584777df56f6f293e2918f88db867fabd3a752dfbe55ed33c62c7b1ceff7cdc712edb26bc71ddfd86961cd82d0fd79dab51b5b1994dd8f611eeebf4716a6e1170d544eb52bcc27591a1b5186e221e23f2618e1c02d6ad763575cfa1ff87f63061a0d3ba85efee2b6193ac9d478abcf1e5ba45ecad67be9cf0a5676b62a7eb3c419026cfca8f755fa81753ee0931f7edeaa9aee0f7eecde568c2c1f0}
\pessHexLine{bbc32e81db7040c55b26e8b279a3e9c2c8e48942731b82db3c449af2217fb86714f0d2385c272962b9c35e6751d03e598d379eb84276cf6e6ff2d994addaf12feee044e8c7af3dd615b0b9d46c046fd2468d6859cc749676d9d7a48e603b21d91391733f2b11b94780666598598cc98d75b4b5e6595a7c44f4d35255a138fd476d87d810ff11c175703f189a0634dc0e721d795df8f2789efe8b466fae87f3ce}
\pessHexLine{acaa77abf57cfd78ed8eba9541b6792356d429536f5ca2921d191fd83d7d17f99f24f1fc63496b03fc4494a9c73f77c8dbe3d037a0bad09f4a9ad019f1c402c28351161ebddee9e43d8cec90b8ab663f711a729fa02017f788a1ab1a97af61971d9d85e3ccaf0998288e38b9dc8b017e43b8ef9ddf7f01504b0304140000000800000021005a186644b40400004d0b000022000000486973746f726963616c2f}
\pessHexLine{57696e646f774361707065645468697264732e6c65616e9d56cd6edb4610bef329a637d295e85a3272f04f0a2448d1a0496a58055ac0b08915b9b4d622b9ec72294b2e7a2b8af4d45e7a2c7229d0f6097aefa3f8493a334b52946c0569055ba46667bf996ffe76555e6a63e17355596d542cb2f06b5524faf6b9284b994cd4755179cae99cbd984cc22fa42964f65ce7a588ed8ba58c6bab74f14cd745d229be}
\pessHexLine{167696a969f8a549a4095f16569a05027fa68a4a5a7a78defef02378a570416480df85302b288d4cd57268c5349350a93b09a248a092c2c43328755967826c81b060671274218776a64ce25565a62ca4da8014a88a2fb14c8615fa0e68d28a2296210cf7bd42e4b242bfa5a3d227fa1501559e2e65010f02000ddd677a3961532e08136bead8d646c2047d56b8b03a333a5599f4bc44a6683b914bf82e8723b8}
\pessHexLine{ffe1d7efc19fe31bb2873c685fe0e814eedffd99ef8f07d315ccc44292641eaaea953d069dcb6b71ffee2f46ab303712fc062d700fd21e5ff97efef128d81f079e571ab510565280b49139c65427512cca1d6ef8957bc7bc80ef6488ec017eeedffe0c37f8fd16aa011891a825cc49f0d3ef68b10a636112b23e5da136ba1643c46bb42d6ab7f9e323e7eb696324647f3219d113fcb42e103282d3a788037591}
\pessHexLine{ea2c71b68ec125f5e4f829243256890cd82bfca03afeb369ac92bcf4bc8e6c5723d5aeb03348866cd9f98656275424746973c232a36a497081b8b914e4c8ee0f02b4ab52ba38f8e7ea7a6659ef2060d5c33dbfd10eae46b4a1f17eaa9767eb4a4e587774e58ff6d03982dd34b8adddc61b6d1b4d5af8ce4593c9d44ea8638eb610c6572ac4deeb7636fa7724e86a63ceb9a7f4bc541a948bb4b9850b9432c108}
\pessHexLine{e597d47777bcd4248a2d75bad54cdf763875a116217602b636b824b7058fa9be811334025d4db051caa65c5ab839e6a45e32ae5c62d7b151c752541681aa3ac539d1a3e8e7c38321f30c3e98a8568f13d5ea215167f07f3055c8f4a6cf94ac7e085385b90666748ab3814b35cddac518d7903c721f376d9010100ec46c0517c980abfaf26107b5fbb14db6a2d2e3e275012109c784c4837ebd47a92a384a8844}
\pessHexLine{fa38b60b4973ac2dc3d01a813de8bf11d8f1fa961b1e1f86bbc427875d4bf33b4fb920187c1ab93f1a7800fffccd7ef09668ddd803824cd422c2e9ef2287631a699338af33b2848f1e6e4f87cac779b6915c6ad32eb7f73ffe429e22463f2fff81c7daf5477090c78ed050e47a8898e131e67774350a7082f431db40442902e289878570b92ef7842758a92b6515fe9cf38468d6a88a11f793935eff6c0d66dc}
\pessHexLine{b831947b40372e923ce937474cf76baf416ce6b280ba52c5f5566a1aa6dda6007d6e273b3467c806e2dea6bb84d620e9941c6eb21131bff559b0fbccbb7883b5939776d58e6dbf3906308dcdec0f708c5f3687c584ef1fdd4d2774f711bc1dbc7f3b137972b8d79e19ed5ca263e69c7ebd6773dba8959be8fec659738e47ea6f0e1e8f8df69461211d355bf3af2081df3f18e741380a0fd6c97421f70f196113}
\pessHexLine{af8573d51be53c2f700417fd84ad0f6383d96e5d375a5b367d2ef1e6577d6b2ce55fa56910e6a5a159811b9af2c27bd380a8bac677f38f373f1e7a9a59d1942e9ce07f73747a1eb49b9c0ce3b53b65bde03d39dc24db90c814de45959d79b0cd9ae13d4fa28d5dd7c77f01504b030414000000080000002100f052246f5d0e0000e02c00001d000000486973746f726963616c2f57696e646f77436f6d706172}
\pessHexLine{652e6c65616eed5a5b6fdcc6157edf5f317d3257a656b212f4c18a0244728c18685347bee422c8c42c7728d2cbcb8a17492b2780110441f2d6166df214a40f019abe1608fa9ebce747e897f43b6786e4904bd95b37ed5304d84bcee5ccccb97ce7328c92459697e29da828b33cf2653c793f4a67d9f93b323e53c568b4b5f91bf13054a250b1f23144f859b290b92a84ba907e29a2b454272a17c56985d69948}
\pessHexLine{e4491a95d50c03b24094e79908a20b35db5c641839928b459e5d44892ca32c2dc47954864212c9244bc5344a65be140536a126e22d51844c71a64a9527518a1d46be282325f22a56222a465581eea90ab25c0999ce840c3052c4999c45e9c984b71d2e175919aa02dbf1b3d457792af02aa4ef57b9f497bcc75059fb02c5bb5995472084a659e59785abf7996660028ece7b17b93aada29cd72fcf9562b2518e}
\pessHexLine{4179524cc4e6d62895892a16d257e2fedb0f1e4ceecb85ca356b0f340747d902d30a1f3f33b11f9dfc010324385ce88ef72a999655723f6fd7344d6f258b380a202bbbf1ed0b5f15c5db17caafb8d95acf88f24ce6919c8273cf4ec56d71f5d95f3f1147efaa8f549e89d363f1ec91788ce687cb85da40c75d480b8fe2d171fbfcf8783492d369aece401d67bdbd072adf899fbea69fd168a6023a0d64e15c80}
\pessHexLine{120d19f342dfd1c88bc9ad273be2267e779eec8c52c8025ca84ade10cdcc958ca34bcc9d4665a1f737ee13fa148446425c7dfbbd0372b7af3efb66bce5ecf0ef139ae6a27967b5f9eadb7f8c468b3c3a8374494cd86262f4f5fae5b00e567afe55bd2f1e7781069c624f38faa01766317bb53106e0bcd32528e4e7e288a41dab8b4971ea9172b8f53bbd3c38f5a079f1f218638b2859882c8d97e2c8ace9f222}
\pessHexLine{eebdb49cf8b2283d399bb52f8bec9c66e5d0f4d1a83e94b14d2f0a8295932d7b67332710575f7e679e97e2eaf3bf0c9e9907f53b96d4619ff4eaf33fe290b1f28ad3ab4f9f0b874e8833a7a93a11deb8ffee6a09d43fbca7597446f3e90747f0b200c72cbc3c3a094b9c6729f01695d159542ec7747846202fc9661eb144dc0b82491ec45a13fd30cb0ac837165054f1d1efb39938c5f9fe6c78e0cc9b56d2ad}
\pessHexLine{fd2c8bb572458198ef6d939ac0a4f34a091517a4a17e3453b5d841743eb618e7e4781f8f46591295b64d4569231982adb5f6e28478b196d9b39730a2336723727328236f9305a195e848f7bb21ecb5317a4782ee235eb5596a8aa6c7dda6e12d6a96bec5a059f68de6e71ff8f11be2e3fd3c5b1823fde2b998dfd6845c31bffaf26fdb446fd0acf8a09befc313ccd105be82e4d5177f5f1d97eb71d376dc6800}
\pessHexLine{4a881fbf8313e80bb901105bc6e42dee4af66c92086b79474197c93c9437a8fb790f436b6b47a257ef70e997ddca2afbf4e055760d6a651f0cb37ca6c8973d2398f8407ca877f8897856cbf613969b13124082f51f6c5ed402208d5dead60f379776ab19aa9ba81bffa83d45c7b619d5c06c833270f4edfbf3af18646e8a9d0dda89c19a509e2984077875e4b400604ca0f40e3f33c414d5543f40261f888bf1}
\pessHexLine{a4cc25828df0623c9edcaae7efaf37ff43b16ce62f317f87b00e68837802405566a58c57b6cbd142f67186a13ffe8b911187f2144163508aec7857c414e960d4ca080d759d2188c0363994e9c54ebe2435385379c172d428c082844b70057a52214b81014be1c7d09f5140318b4afd48153a38e22981d6381ddf4107104dd52114fc49013d0295040f62073298aa6596ce08d64491c8384698a4e3c026eee3e0}
\pessHexLine{a756ac54c9dc63ecb38da1552ba883b2d4c109694c83336405a4f43c17fd5a09bb68496f8c2e96323500501398f7b4ab861afdace1a4af65d9b49434fadbef43e986530411d4850dce453847ff74e9693de80176df2f681913304be3deebedb906a7a352b5b20fe7ae7636d4c4020a79003d1e8baa207f2ff8af36da508a700afdb59d3f73cc839725d50ec702212e6f83553fbc412769a64f89c20ba63b5074}
\pessHexLine{78e2342bbd134c1e1b6ae215cf144802aad025973be197faa43c895b5c3207ca0acc89b1e56e908300ca53790e55fd1f2916639705e69d19f3cdeb35ccd2a056432e4949f7b65b5510472d6db7e15d78e986ea588f32337dccb4e19f77dad3a721525dfe83aeff4286d77c76b47e5f6aa07bd5957afa6a51bd65452447ef66a94a16e592138b5aba26e9ea498337b3e05448d93ed2b17933c6221b6255340891}
\pessHexLine{fc4c41adb5575d433cd769b5fe413e1590acfac7d448ead527e0d55a8437cd1ef035a962a9bbfbdc3bd6f1ddb0ecc51bbb6f1aede9b2a2ab41be0bfada7a5ae77149ce1f9132e5cd6091e24497913b5eee0a00b9a03439e72105cea34c9a5c56321e51f29d548950c8c013b61f24dbd45f1f759a55e9ac03fce4413c6e86f429df3c8571984412094c3e138f363aaf8fc948ab338cec8eea4f7b6c8cf59730fb}
\pessHexLine{21257ba1fb38447885442e2f6998a553d705299a0168e2899c19e5258129e7494056e2525d39214a60153181bdc635fa49bad4373e0e2c6aede906171af1130d68fd0893f6bdf742a7581f87fe3a1ecf9aa0c3bb7a8a19dc005dbb66cf7cc2e3f587ba9df8a8ef913421624c088f218d3e7698218e9a50a4a3055422d2e074bc5a23f0e368512bf1a58e89a1338775bae384f4b8fdc6213d5e6a9e5c6a7eec6c}
\pessHexLine{1cd60ad5cdf74168cb715edf38e482c16da2a823865b5baf0f960d4c99002971bf729005a4552eb2ee5e8981d8c16505e198841a3e9d33f26e0a4dde3daf5535e478f885f97b1166e76c5a389d18200526825adab05c63686850e87d6a7a0d169205e0ba9ce559964050682c9bf2628d49e24cc695861912525a258a6b93ddfaa1284ab9443a53506a4e44f09b96d80ee2e213ead7c53db1a052d88d82c5b920}
\pessHexLine{a04ee4a21ba5665ed3f7ff41abfd57c4ab709f356edf900defe2d5d1a53fa4de41845c46f15bdd6a6a9913b884325ac4914feca1586f1aa51a73c6635645eca0a65ac4d227607c0d7886e616f49c9d8dfdf1206af6957cc0096f09d6fb2eb1212b40e63f48f3da686c7dd21d700e0a7a370cda272b2f26817eabd33faf3c8f7c20ac6169876d6c4d3a5838b265cefebf895bc1218a01fc50a680aa55af413bf3}
\pessHexLine{08b282a2ddd78dc665b0bf307ec318e0300d9c984cb2b6bd71c7ac2d675c73ce381a1b03eb296abdcc98d3039d193bdd907c0860c72677f691ba4239d8055138a371ca025a90ede3140f6cf3e1d5a24b0d1e5c18a71c5438fb0d4807dd7a96c6f0cbbae6f7d3d7ad269b7acce5e4d69e15765d4e7674cd853649e4d0b0f5127de35accf65aa5977aefac8050ad57daf9a0bdac72858eb32f700263118d3d5469}
\pessHexLine{90c5b3553eee8a829e7424a191d9615999355a0d80c4b4bba8122be31d12d6824a092f39258bc25c6c1cc44aa60751ee575139019027a045e8ffa0e45264ae0a55da79c0d8a01834adccb3385633820c84b6d73364dcf6d562687beafb2542ca46a26de64232ad836ccda14226306284cca5756b86a83b577c5f95e91ba85c95559ec23795a10b1a7e5c51c56524296f68fc1d958d27e25e2954ce81174d9c82}
\pessHexLine{e17e28623955711dc11351c5959e20962727740d97f52a31cc274fae6d2116c61b5f43e9485fc70231df5a0f7b9b248ec45f230429a3e3e8947f3ee634662cf64c58b85eba1710fe9b1962c80fd8efce29ef6cc371ba6e9b5b6ff63cb7758ac6270dec9e13e97af37bdb5d1fa37c7a6793513017e474f54d0f04ade8a58da8fba95e536341ba8765dd75ecc16531ebfff7651115089dfb86a0af9c5cc3b36eaf}
\pessHexLine{bb6223aed67fb797712aff986159df3f35f19d4cad32655b8e6c1246632175b067fc86c99c5d2e2bd61a5c572b9714e65130c497bbdadc614d3ad6631bc95ad29bba8a1515593aca55a07210502e2f1fd223a452344643ee294ab982baf9dedd87c2b8f9850ea47852228ba2634664dc9ed9a2a737f66bc4f8f288f1a9f15a83c163cfa85682474c729eaee2032bc421eb030ddcef8eea982147417d046c57f4}
\pessHexLine{60708e9d045c1f25819d60a13eefdcba4ed03555bd04a987d9d2bcb1f0a77c2d80d78f85ae80eebda933d6c92dd79451dcf0065e68368185550ed8d7cb1eef6aa74a34b8320c12daa0c2c94e7d4971038fc53249466deda72e30e8e82cd2fea7f531b5c1150b18655e25645da6e43ffaf9871fffb9e5bcb6b33f9e88fb128682c44c9c4467c617b54668a24bb651eed17625605793d1c3306a3ebfd0139b35ab}
\pessHexLine{297f23b10b6314b30c6491d41b626cd4b465fe9244a6a32a8d082e12ac89a979569a2c7099d2171e51d7509bf379cdb99c90ee40ef56a94ff326f7d2a7e8c05984243b990ef74d6bc3f9d5c85f62e4da98093111175429d55ddf5cb1ed6b92b8f16a18b0d938f50143ef8e1d9bcafb931dd2556ca6b1fe18730e3bd994deade9baa3f9cd09cf7f121a98e907cd4dae0e3cac50e34e1b3c3410316321ddb16a6a}
\pessHexLine{bafdf406896b9b67bc716a6ef27bdf36e81c6202768a536bea9935b3bbc76132dd44352bf457173ac8b8037c69b3ae66d707ab61df81d813c4e70dfb2cd6f72b07c3a5aabab81dfb40dc3d71ebb708df0e9fece07fc7625cf3fd8c8e2d6a25e0295edd03e03453746a1cce26b172393f06c53dca86833c4b446750ff0b92dd7a0592e579cf33edadc4ba6bc4a38dac55aaf213be16ffe24f62ee9ec318484557}
\pessHexLine{65dfbf75aa47f617e75aeb58dc1ce89852875da77df9f5c1793f9c0bfdbec874dd4f8bcc1413a13cb0c149517169a42044d576ee91a58794e46b2fd49463ad197236f3661172ff68ea86320e3cc32229e87ad56a80d79b423496525a056d66da8292b92edb5664f55fc3ce9aa003796db4c0b371c796847583ecbb616a6e905f21ce68f8495f58ad06a0eb51d151c7bc8efb9d178743618ae0c67dd9201f838c}
\pessHexLine{55eb02575f0e1e8cdb135b408c4dd13c6bce799d5355532e71e3912eaff0eabebc008e916e7860aba8f5fd18df0f900a9b3b8395aa92358d96c434fa69a7f19d0a660dda85f0c6f6f6070af0a2ae97bca8a41e2a5d385fa780d69669c8c58ed6b44ab215db2ecd86ad4986ed560bf8b0e615023b34a3f8f56d02e3bbd3e0de98cd43a39f7e840d0c325ccbc9a08053f459dd730141a4621800179914a2c5eb3e}
\pessHexLine{b2fd37504b030414000000080000002100b579b2def80a0000692300001b000000486973746f726963616c2f57696e646f7744656e73652e6c65616ead5acd6e1bc911bef3292aa70c7f3c262999b2246b8395a5c046ecb5601a1010411e34679ae4c433d354f75024b3bbb745905c030439057b5920c913e49ebc899e2455dd3d7fe450a2b46b1b20a77faaabaabfaafa6ae8309e0999c29b50a542863e8bdc}
\pessHexLine{f72298474c5e483e0e978dd0cc5f9c0f87ee372c0d6ff9efb84c7874c613c51b8de7cf7e05e74beecf531e00ee9af0677ce973a5602459e24f4124c060c2132e5904a330617205b13901c264364fddc6a729c7af299f700951384ec36402413809530815cca4f803f7493a5bb0158c5628ce17f3844602ee8b005737a498e32e7e0ce942e056850f7e0a3888f215a8b9bc45bd335121aa8462523cd55ff951e8}
\pessHexLine{8312d12d97bf560d5f4451a86801ce0ac963179e3d6f242ce66ac67c6ebc70c1665c5e86492016c60962c613503e7e04701a4e3ee03443672a33f19a9445255f9bb3b2c7f3c4e89e0f9c91c52a7f3c0dd3af832024875b394ccad56b540a86291b855198ae2ea4188711071ac5efc1dc4f73b15ab5d330315fbe8e2678bbe9347ec716f066359261606e0d6db5e223a614ddff6b21244a602957c5a0b9f34f78}
\pessHexLine{a5cac0817c808f0117e37143f1d41333edd8982d3f72ff8ccfd229ec77bbddb5b9379cc974c4191ada1f74bb6b0b2242817455ba8ab83b65b7fced3b9ebe85318b086ab74c866c84e67e1bc30d1cc1dd0f7ffb1eaebee1bfe752c0cd75838d4692df12c6c089cd7c138e4e603c4fc0c3e7dfe2440c275f41bf11f0318247f9e0b07ce2ee4f7fc52d3fd92d11025cf932348a3924346e22f41c230da52084f892}
\pessHexLine{21cc302adc887b6aeefbd06b1ad96a9be43cb8f46d0d35f0dcc05cbd73737472d304476bc68c24c4ec649b2c369fc49c0201a54d248b71672e84a19c190b080a6f783899a6d5c966a361110e3e9341fd093490ae66dc354baa403270763f48d43dc1d0ae8a8713e87f8e49c9d1aa0120177015a84eadf126063d3aa363538b88599818af9c8aa59eba4629c6dda73a877ce44acca5cf4f315c02e59ac4e2cdc4}
\pessHexLine{0c0f30606b346632bc451883b96d8c0b5e6ba7b3c4b1b7948af030f49af67861c9117cc42b77de33f585207074829a443c2d2526b4d23ee895954bf0b6f8ad7237a8b702af094b2b7ac4fc2f24d5b8e6ccaa6e61511cecdeb268ce71cfdd8fffa22de6b953cca7129356bbade7f4f7bb1fff5db8250380718da7373fc941a801907a5a4d06cba6510431e0dc73e3e737f3f0761df34d57ade2580b047d1259f2}
\pessHexLine{b35cda2c40388eb61aef0b953e0d1c15bbb5981318b40ae8531a83e9ac0a127bdecf438a913c5a074a26dba2c5f985a0d9ccd146c1aca662511587293099a4d39318c652c4a572a285da0c65339d67d682770d2c45e7a0507fca9209a7cc0afbe83d1a1ee1b042fa8114225a61fed0d675d00eede6ce3b2cf3f6508fcdb084055a5aeb1844cc27ac2efc2f5828b7a4ba0f36d16fbb6af8dfdfef81010ad298d5}
\pessHexLine{4ece44998c411b6dee68e29aef201109a7fa81414b5f3b57684e3c63925f5374d20a850620f03aaba65d67063623ac530cadec50b36383a710db6e5776daa450d9fa507220c7dd1323a21408c6c7d635206c4cdcfde527e8f55b71bb970786cf14320c010b845ec531faceaf0a69f9955f17de59ae70a5b6d444c192c49663194d5db9bdd28a55ed8abe5eb181b2cab13548ab0cf922519581248cb640114da4}
\pessHexLine{5b99a79ac7103047e8857aa70e330ae34ce96b0f5d38a487f7f8307c85d5b5548b740d2a45a31d3e2b310ec4edd09f72fccedd742a39467084455dcb19e27a9d0a0c3324c32521792d049c7e6b58d08a7343f30338c3312443dad4a6a9055bf30a0fbcd13c9820e58b48eba1de490945d7f8635be2a7ef89a06c3a4b2bf5545f414e78ef0bd1c2a71a24e83f674b2aa36b4fe59ccad37a0d2354398eb9da2c12}
\pessHexLine{8680aaa1612e3a951c87bca12e62508c899326ade40436b8bad65efdd6cf14f9305347271a9a92a7489578809c1b59bb1dfdbe207748aee7336f96f1c3dad4f704037b70a255aa00849cf59028cb32bc4243d3a43dfd5a0de03432365c6d656f63dd04d275db742c6891bbc44d934eca20bc9dbc7674b91c89e545c14f6d4b71e2997ab92bab2dc748855ea3073a39c233e878c60395098b3e3b45d09a2763b2}
\pessHexLine{89f04a2c9ba46d6683cdf5f738b536fe4d970dc53006b750a1516baea8086076c5245cddfd095b4d37620b8fdf7862ecf1e50cd90caec5de04fbbe4995246c34bb6ecc66760fa98e409c48a0ba807d1c5fa620eeab44c418f39233a330cdcad346b1289368bc23cd3529655d567bd17eb7e5c4edbee9ed747056e75f60f03b7b18ff7bcdcf7b6d9309f4da34240a505e3a7879d03bdc3f181cec0d5ace2542e9}
\pessHexLine{f31eb4c0d9df3b7cd9dd1fbce8f57addfd9683640a8fb30b06e6dc916e36cbb27addc343dc31e81f1c1ce4d2f45a69120b2d1f9637f45ef40ffbbd17785277f0727f7048dba83c6427b58d71f126a35884413aadef8f9d29f5f53718e6a5d82e43d1868772b5908d02452ce39204fef99fc5d64b0c58fe1ad3a2ab5f375deeb4f39ed659afd56ecd573fa544683195eb5e6b1934b137f232bbb5eeca0d8a3713}
\pessHexLine{dec8d0e98d770739a3c605ef0cdbdeb4c2a94d4948e5c5a40f6d2868784ef96b37d866ff5179aca3df9ae0395eba1038b3b8ce0f33e62fb69a6f7944f9362b96c530bdc9c54454e0aa979d772a25325a4922b4bcb3fe72054b2d26558543fa25e853486146cdcbc3989e3a81eaecd22ed9b49259e6ef546f0d69df060eaf40e1169cb42d36e972fc62e3e322cbd3db1704243e46ba423dcd6fbc4ef6cff43dff}
\pessHexLine{fdcfa385b7eb6fd69ca99d6d4bd565c6c4f531b583f6ec7b3cd1b3c654b6998a35f5a9854ad4314c7485c9897f96f4463a1076497abb931e22a9e704823af2a3579cbb97427ed141887cd466e4a3bb1ffe819ed305c53cb41c6768463f7216b9ea46226488e11c911ecfc1ce36a9d1b519efdc1dd20b712b5a1714d23dab163151a32cb6823cb47eb96ec584804ac827f0ea512f2a03ab595ddb914b465da0fb}
\pessHexLine{ea418dccdb117a9382f20c99b90dd3d55a436444223342a194280945c39616eef83c8ccec25b0c712f1c8fe9239e47c576adc61053327a10e74af1bf90b4df1653564e796386a9a1be6ce2542a646d8cd6d18923c3f22955a3565639fc18a764320d63e2a661f381c30b89bdc15e61b49a3fadc1e8b7b336482b67a15b4ad73686f5441190b944214d78964aa9f9f1aa5a51947d1749afe41679a8505f7aa6c3}
\pessHexLine{08018650a8ef51f13e4db76b33c7b67eaf08412f2f71b97b48b1d2ef69855e9a477b0a7dc633d8c3590956a417a95012b620573fa4842d41d49fee9e014a09a0b8818cad17bd45ee412f16894073adad5078cf3e672e7b04488d9e85fa6b3cb74ad8026bd5ce9544afff3c28e49383ac4b4a7eb043adc24b673a2be6f5869a89c8b775d5598f2973ca1e2ab6a6bda1e9fa10ab79beba5ea7c75c93f9630a13bc}
\pessHexLine{3afe0ac6a14452f09d0132de55804d2a0ee8c4b1318a11ddc7bfbd2d33bdf221f4f6d6b3d9d5062881ec18a8bdd39b90c2d0efb50568358ba96b4f8b70dc82e9fad72759f79e658ffc8b4701e2acbfceb41b1e44b2b3d95a2f4a717d75adabc0d46f96835b52403ea937b0c0b3ca17b830b02a17f22c4743fe7b64e942d5bc92a09ea28ad5c46b7b65984744e84db79c2759b94b92353fa39713ec2e29b4c435}
\pessHexLine{3c9b4565e16839aa963bbdda354d6e4da13364c52afbf8ba961d2aeb0ecdbbe5da37a7fa25f8438d7371a18f556f508fe50cafdaf57a454e5b8b457ab216ec593c9a9bf3f2bf53d944cf57f379cc96959cbe83534a114aee2911482bdae6113b716c35c793a8eba56c96d57e6d97a9cdd85e9097fec8a5a0555e07632383d8535bf59266c71b4a691df4ef27f4beb6fe7f89fc1f504b03041400000008000000}
\pessHexLine{21004740aac082080000c71800001d000000486973746f726963616c2f57696e646f77457261737572652e6c65616ebd584f6fdcc615bff353bc9eca55b91b5947291b403614f850c05665450102999825679784b824352497de350c144d6124b7b6689153901e7a68ef017a6feff910fb49fa7b332497e47225d7296a405ecee3ccbcf77eef3fc3659aa89c9e87599ea8d013d1e4268cfda47c2ea295ccacd0}
\pessHexLine{bc7e79717535b9924279c12b253c39407f5af80b995bd627e35fd0b324904ac6392d8b280fc7b3302725bd6425d59a44ec9354222b949cd0396585e7c92c9b171165fa1e12beaf40b196624d8158495a8a788df329a8b853e46112670ecd8a9ca4be7125a2d017b9f4eba3b408213be581a44c2ca55526ca9fd02b2c2b29b095691466f4e58bdf6015c67902c9f0ebcb54e2bf98255e0014a9b4c4b8cb023154}
\pessHexLine{b2161317dc6529b0e05b144b924970398f22a8a71295d14c464949828fdc1782993e0fa39954b915276a99919d15f83f9993972cd348be69b6092cc3bcf065369ad0f8132b86128695c6fba548a53256ba30405a0984a6ccc38f4f4fc3c50b6c10b067665e5c1622ce8be54b602894c6af269d33a739ccce442b4a607f6090e52206333ba653dafefe2f23fc7c0e84d629684fc3fc0be9510ce2d4a29a3e49e6}
\pessHexLine{17f745b8221b04b24f5ec7a3116d7ff8bbd98db7203bd5224f78312f627269fa19a979d4596c7ff88765ad840ac52c92f4f606cc5f81c3d13bfaaa16e2e696dece8c6cef2ccb978c60babe618bdaf83ba51bdabeff1355a2ce587efb86fefd5d8bb2fdf6eb3d5ac94e0b9d2020e4d94041b2379327ce667242af5fbf265c8de5083bc278f5d89648ce7317fb78cb0cee0bd155c29094ce062a9e518610a2af2a}
\pessHexLine{4cde24ca15599678b738aac245f071673516659807060b5c405708182036227b8d551b12f3a60f82b62adb23657b84734aa1da94d61c0131adb07c4232ca241d5b70e3985db7c8b5a998b7f0f29b262eec6b70b98ec35c20485982d521ae1f2ace35d9fc5cf2337cad74201c0e4326cb827c89924b16c15d028fff8e3db81099631d1dae693582fafa4d650f6c2de27912f99a8a95b6461247ebc64327886c37}
\pessHexLine{5589eff2ca69dfa80d5cea9d99ccf54660b8643282cfe330a0ed377f64df6a047434a564c776905b75b298700eb9ba67ad80c38675a884abfe893485441d36f1427184edf618c7da907b46f20da4a4eb09ebe4ea54ab5648263dbcc1a73ecd82baccb4a749d71259311b3244fe98297a46b057e39cedd0b70d8dfba4bcc10192cb3739a5b56e5a7f0e5bfb1a39e8d7618c3cae9316744e8da043ceb523e60d71}
\pessHexLine{c0e5743d79c0e506227050d1267a57b4668d77d1ac5d71bda71e1e676bd713192a1e2adc2907ec9437fceb9f559e68b370eafb9c40bb62bdc9b8efa19d4e984b772e10f6b75ae81ea043786e243ccb1dca115cfc0792c360e27e1840ce0d5dfc26c89a5c88c9ae0adcb3488af859a8bc22cc27a88acbc2341095f3357543f9c6b1ed07ed01ef1f50a85400e290025d91bbfa7005fbdea8a103dce17c8b6bca69}
\pessHexLine{956e8f4daadd0ff91282a42a5cf145b517721d08e773142452d44ff61b539e7426dfbeff33d6fc6468b547c19e59ae0a0f8d83f10c931e82339db0b6efff1038fd92d32664329ab7d7ec01958b55150cb9e781dad5d7272f13374bc33bf8b55d68ac7ea7f154035164efa7cc3e6836b0ad50a8e12daa4a36421ad1afa7c7bd1788f46995f04e8e788b7ad834c52e0d7b1114e386baaa102e8358d9e8762f6855}
\pessHexLine{13b2c52c43ef69703224dd04c7ac5d6db1edb77f8500e0c4b929d870720a9ade4c832aef35fecc6c02bc83cd6892ad919c59137d9f426b6a6f7a5e3288d9b4e6da85667c00b10630a281e37dbcea63bfeadc766857a7c63500327e0d9bea6583e4e6ac9de0388fc1c5a5033c116d75567378b306cce119a271ddfaa6dd05ad54e86880b1fdf6ac25cb460b734c9f9e7dd639b7711adebd1bc0dae92aecc672d1}
\pessHexLine{27ed446add0a233aadf2cba2fb985954386b93999fbcff654d5acaa55bc4e16a27d07e8247c02e78941bd3854ef57aa2a139fe3863e22509b4cb0912a0ae7b3c21a165e00912af78eef238efee66a48975a14735932af519641b16b4c879522b13c23819248b24c604321319662aceb2498ca12bd343509d1674f9708d40ff8b22d2eafc4c65ba2693ed91145ac9ff988bf1c9915100947555906b8f344125b9}
\pessHexLine{b1699db28f4f77aca6078b55afc8771c9dd346dd6038cd1957b777753309be8e16de4196aeda2ea76e849dfaf46db77335c6d8b5a3038d6bed3145841b758ffa605769b27c89b25fb708ed1cceed5ac91d0c5b890bd86ec8bb1c18f22e6f0f360ffe95e422c5bd3a42e1942eb5c14d7db86ed67b7e61c83def30e5a3eb21255a07b93b3130345d72d3badfba768615968da7a5a35dc783a511463fac1a4e7a89}
\pessHexLine{bead1a6639761e50b1d7437c94486dcf369cebf8ca34e33ac0fedf00f7a3b131350b524566757adc058a37aceaeac3edc0dd7e0fc07bee4647761dc72cf6dd4e9e3badde1dae191d18f50e86ca07c6c69d8e8daa9d6a6532473370e8a3026ea32ff502112fe4b0ca30b8cba352fdccb9e800367db23b76473b918d607bf50ae45b532e5e705d4a3caf4843a96b42e817b2f2a98c620962102e8231809b895918}
\pessHexLine{85f91a71ed253e0a077f0e8ce022ca2a8c67a142c75e54f8755141fd29054c1688684e979fbfd25e4c598adbf5d72e87eac1557ffcb3f8e31fcd9222f63b1544ccc1c3e5f36f7beefd0e9d265883a45d90df4ee9c901a7378e7dd8f13fd4e9cd3de7ad4a361ccbb8e2a71fcdccd0cc2a5ea184c7056dfbcd6fd9e18d854d7bc84c1e7173ecfc1bfdf46337eece1f0d3dee97b16b20fccc8d27472c68bb30ea1e}
\pessHexLine{f7fce7c534d1cf918ce5393f30f7bbeda8443374defb0ae2b47362eb4b0debfa68a6d1f03ef26926921cee679d2441bd2e370082fad6e9f1ee6d33e307b71da2a9be1cadb89a7f92b98b628abed2e50f93643ff0aaf1aa3b0ae029b335b1526e5c2cd905fb9daa3e49eefe6721fe7069106d290a7e4e1660f47810b6e9139aab64491c8b0e5ac02abf487499873e80ff07504b030414000000080000002100bd}
\pessHexLine{c36408d20600001e1300001d000000486973746f726963616c2f57696e646f77466163746f72732e6c65616ead584d6fdb4610bdeb574c4fa1129a697274eb00891b3739d435ec140162a4c48a5c496b93bbf42e29c90e0a144511b4a71605da5b914b0eeddff22fe9db0f52942d3941e38b45ce0edfcec79bd9598bb252baa667c2d44a8b8c15c94b217335df5565c5341f08bf7ef0f4e828396410f3f15864}
\pessHexLine{82cbfa40ab8966e58ac67e5372a0f4b40683fb5b9fd19e58f07cab5242d6c467ac68582d94243526ceb229b1ac6e584153568ca9d64c9ab1d2654c426645930b3921511b2c349cbeda25fb394f062fa69c0c2bf107467302da48d553524d5d35d0aeb82eed574c125f001f60359f704d99734c18251302c6c060433199d65b859000538dce38d5ec94e35b1a6b7ed670999dd35ce99c98010ce0819a3ba0a686}
\pessHexLine{5a0d4bec4bc117834aabbcc16ea373d2aa9139cf69c255c96b44656b0c3b9426ec5e4f211259425bf707124e988a615717c20306d37d0ef69cbe19a88a4bb8899f9c9e88c9b75060cb05642584dd3e86acf4a4ada407fc8c15336e063358c24608de9b92ce689b2e7ffef3073adee7afb85674f6daa66e8b5ecc15228820d1c8c5b328d49c901fe7f65848e40dce974a6ef94438b79133e75bcec7feb3a8f2f8}
\pessHexLine{43dadea1eadec3815bd26cde5b89723ced0949255dbefd23c8d88aecd5372aa733884f216e5fb6e19ad0001e1015bca67dbbc7e52fbf9188731210dae5c45b171de187e9a465c3fe10eb44d1325c3dee2612346485b840dca3eade7e52a8c9c37b0fb0bd8f515229630d0031e874e85dcac564d5df4ff1aa4b58a8c664d5d10beb68e482e8825cb5a6242df75a393e882e12cde38b4494b0b4d262c66a6e73a8}
\pessHexLine{342f09b41d8b82a72d7dffb7d12e9a2f297abac8b8317ba826c17532528ba3a6b4c60de994769c122c8aba246ddb1df0e7a721dd0da9dbef62ff755b4049c951ce91dd2c3175fe38cf77a74c5bc3c4ddd3a10bb570041b9d630b3da7e397f1aa2163ff7b503426855169f03bde6775923153bb00c4976f7f879f86d7897d4dcba64873f4472d46af81cbaaaa38a7be42a6e444931e175805b1503c82d26081c5}
\pessHexLine{f29b3eedfa5e125a20cf534797d43465dc79b9460f3b68cdb37a635052c7eedc9a67cd18b479053752ae35aaf51608e9d276f9e35f87ce3856ecfa9e97b886ec7958b50474b2ad9b890028bafcf53d450fee3f44eeff1e7e5fad240f80b12b5d07e65d8c43fd7a51a8e2f843d59b3af5d839b0d6fa00fe5c061a4856efe217c05704570ac552c5d2c334238f6ef7b484895b7827085fdbf4f8c328b21f01c6fe}
\pessHexLine{a8712a95947c02c1184b377be2b399863843bbb3d061503a1c26ee08f57d6d0d58a5aaa6704180173c13c69ec4a96d124bdaf8f69186cc2ea9b308cdb665c39a16a5b9b3145488a245d788aaa1ed3eab0274a2ae176ce0d45571f7350595d57247367a8409cacb9a6d51709cd1975f3c725b1b8c2f181eb07abcd6862e912ccf53bd7cb599ebbd6a9fe1752251c6c1c976e5795fedb955b0681738516210c93f}
\pessHexLine{d8eddc437f7f68f6f70f1f2a89be0ed5142aced9a248278a15c63b77bc3949bdf2f28f5dc8dcd1ff9d147610233632aac0a8d34e39e44968870037bed9b9ed8ea146f6ce4b53a15f69d43aab077cc6f5f972968a698e0108a582c372e6e9877189114e532346c8c48c4961a676eef313931b255a6efa03f6f6bbda0d54ee4ed7289cee6d9bfbb806d71e771bda9cc78c576a6ec9d9c835104b0bb48beed992a1}
\pessHexLine{7d41ed4637b4e4aba341289b74d926a66cc6696a6dda506e6db0bb306cc4edd0ee58b8dee9b3a21c1cb7b2b85273c75bf004364cef602defd5a4d5b1c1c070eec6663a3653cc9fd1e72e92086e3faa601138246ab0aa3e7fbd6c67f55ca55337f2d21bd9ceb91fa00e0f32d9c97c43dd40a9d18afa2ab9d630eb719635da0e6037d067fd12a7d1b025549f8d7d725a9d5eb67a211afae171dc48cc6129ed3ca2}
\pessHexLine{cb77ffac5454a0767c450848f0f9ddbfe14ed0debdda315af30906243c54e1b29161501b716a0c5a013ce7b8a8e4387c9052547b23d109fc7d0f39e92e0aedb71f9da30db9b0fb2dda7cd841fa49238a1ca9b12dee904fcc72823e7095e802b5e9f260856eee74f5b1e602bc724b38e8dd126c209d2d01c5cf68ee020443ec20c377953435c3a5f8fabdc46d8a16649aa206807b434b401c29f248ddab853b0c}
\pessHexLine{27e341d8267c39ec9dea21beed30f98971f6e52096718e66574ae63d64271df0d43ece48ec9cb47511b509f79c13c3607372c83198184418f7a8eb4a99cab99b8c69d655c2f58e149d6c0743afdf869643c32d64dc635e4dfb6da4dc77d2f263cce872bac11c04fe84a6271da8596bd212e546d330bdda977e1ed04ba6e572ba4523b63d9c85261e5218bb3a0cac8d5b272c421a6476e2df8f2d7a1c2e34e820}
\pessHexLine{98035c9a7b2cbfeaee7095f45d812c4dbc6eb2b3d9a03c6c096dfacfcb7f504b0304140000000800000021009fdae8a1590c00005c28000023000000486973746f726963616c2f57696e646f77466163746f72734e61746976652e6c65616ead1adb6edbc8f55d5f71fa54d252b891b229d064bd8b384db2015cc79b044db181438cc4913436c9a187a465eda240811645fa54b440d1c77d29d0ee17f4bdfd13}
\pessHexLine{7f49cf3933bcc89464ad9dc0b1c5e1ccb9df472ac9b429e06b9517daa8898883772a8df4e2b998e042de53f6fdf1b3376f822351a80b79a84524cdb34b39290ba5d3951df6dd3b1515f3035da651aff7d9bd9fc1a12aa411311879214daec6b184893293521530d506c6ba98c3545dcae85ea6555ac04423c854a6450e3a05015323cf4b994e963d236748a83401bcc497468a489705fcf6d5eb1c8ab9a48518}
\pessHexLine{441a814ac44ca5c22c2157b354e2425ac81922a70f1a8a85eee1c10ccf2eb489f2009e1855cc1359a809e413238ac99ce110d0bcccb258310c3a200ce12169c928807b9ff55291c83c13136945702c3292404b86566c3d9dc91481e39f080ed4ec156e132c627ef15a2c8eca44a20ae8e3b1d1332392d66a6be51d927ca817b89acec0bd7e23a6f2ad41222cb4a75a4ea76aa25086ee206d682fd70780c035ec}
\pessHexLine{5778be29455a94c99378064f5ebe68b3d065b077218c12a4d6ef1338874770f5c7bfff0ede1fc96fa5d1707ed2eb45720a0bb20af032fbde072fc24fcf550a095cfde96f76edd17e0fe0c17dfcb7e75db7a52013489844ed8377fe68ff1c218c155a41e6c310b146fda1ffe117d007bb881f1ef47a2acd0b9122938cfce8db9bd083a3d973c45a3c19448eb4ab1ffe3d5e42994e751c59988f41277226ae7ef8}
\pessHexLine{b1d713e3319a388c4b856fb763f2c4cadab7bfd6119c1312c89c0210299abe77ff11ed1afabd5e66d4852824d924da5e62d18732d5e56c7e4b6cc81140aa4d2262f59d8cde59a6ad00fbded5c7bf801aa0ddfb41ac6723942f9374f5e77fc275f1c0d5c77f31b04963610704a656119d6ce966b41e0cf23f5e22a0b9b89030a7c78e15c4cd4298e97899ea44a1d7afda020804e2d4841e6381d426df86019988}
\pessHexLine{a28af516f5764124e8fa451949664614306fe0b6d5dfd58e118b704c04df4e35de192eafeae958287360215e9732db0a1e42a4ce6ece9cc166d5a130d129da75f39c63ac97e0b9c0c88fc238924384d59845b5c88043df676abcc60fae51e344e253ecbf076f3182a61c3daa50cc11172239d1118a4b738cc53852a2121d31905250e3e018f45ea6c884c1c854227d68ac90e8883f6a4c26d3582fe01c8faaa9}
\pessHexLine{92a820fc41728c9193c202a18c0636d473b0aed46369091b449f4c4dde1b064d5135c09c454cae89265ea466b5e6505bc1d00f0afd1293dffe9a77b57bdd12f8680bf0d11aa76bacc4d06f545aed5e5ecbb0dbbe7de657101604c15b894ed63e83116e9197a86b8aa32d4eac2d84154336060799ced910a78825d4d310ade8c9380f63896ebf402cf36084521bb05c3e09b091cf51bc3611ca98b7b38a53b75c}
\pessHexLine{1b45936dd7a9cb260c27244b761db45c3e0e54aa0a8a73a77eadaf5862d5c54fac07b772442b75e8768b8a7552e712bb78418b9b11b95d8914a9dbd8ad2a82264a8077dc3f5a491415728e345165576fe8e9a9e6c45ca04173dc092acf3ff219618015561917b5515aa12184ae59d57b98ca56d4b2faeb10856c9f02060e380d547e5838d8c1b086b32bc361156836e3a8616e11410366ab28c0e307b28e405e}
\pessHexLine{a07e2e7c8cc84c6c8d654c081aff3cb615c46980db1f39dbacf79a8a98d7d6c39db8168ff6bb067adccd38c736e358be1a6d6184724b0da15dc299722792f918c31bfe1a557f469546285ae4d85c086c02e225bc672f19b8f26870404f81c8b0228d06447b683f9f4099635dccb43cc17201a589f51c1a87d73c795439bf42a0db986ef1c1c98e4881f776f5c4e64058cbdbdc60eac3a2a46855c098d99ab852}
\pessHexLine{c82cbf4bc1d68d1781854925d5432a9d13b4c43d6fd5809feabc6897d075f0f63f8c3e494869d2c71ac453db29848ef9c663faa33da2168b3605de213677819e3e4f615aa684c1c960ff4b92921aa058b0184541fb0dc21c77793fe5649088ac521f6d8e04ed5a4333674a577175098e045a6c1f86238498970909df414d600fbccf490f5b3570cca26fc2398059c07b6604290c8999013f21747e3ab115b688}
\pessHexLine{27e83fa4ebab8f7f8550b10692c1ae086d5d58ffc3c3b9b438301912232c945344719354f000c78153bf0188a7f03fb3c41e53ab89cc7dc854ef482460cf19e85456397a8470b71e0d39c76396af704ea9e8fc3eadfa51ef123f5111fd5ace7248a9dbf35a0110315fb6bd69ff2147530ee2ecfb3746a1a66f0faabf0cc945a64137f4f36b52eb642ed299bccedf4e49762502f46d8078d8bfc659d8dee5b31a}
\pessHexLine{c29e353892d2c94ab7b4958286d8f027c51babd74d78da31c27a9cebb5d298c638aa98db1982ade4ef143d69bd5384a1237733009de5dd2bf196064efffbc77a30aee9c2770176954f458e3d09bbd31907a255403669e29fc199efdfb84d25b4ad9e31c434ff91b79e3220916e9064273b410d6f97f2b4a6026d239bdf7ad241633e45358057615f87a3d0051511b7e673b8b746d90ff63c4bbbc328d48c1a87}
\pessHexLine{380f723472dcd09143bf23985e2fd529f150163cfb22fbacc69a9f4a2dae735ed72154ae6017ab665be51063ce40d9a685c0d0eee6aa0bc553cb7afc4a7331534e687e9bd32c15941da0e28665af9a40455866173463a4378eb301d697f868700dab64fa292f55ac68d28ad0b1a09779a11251483b1aed0828b6a3e0db7a30504204ef40eb180bafa7d6804cf082262f9eb5142b0f27cd7a74e984765de9e0ad}
\pessHexLine{4e3fdd6623a7f97aabe4f0baaa23ab0837edba494ffef6dad0892794d574fd2e91ae3246dbeaefc375a959e3aa06be5ead1a374d72d98fe32e4dda6d8f8d9e5113f41d27d47a1a4c80859101e558dfd1e52dfa0b1b4909fba6f0a838ee75671b0bf88e062333591ce6e35f81e202ae57576edb8e8d3ac7981172ef831dc6724c2895b98bbaeb6cf9be0d2b54fde1ff870f7fb9876c0e31bded79b72abfb7db04}
\pessHexLine{26005d9a89bc5bcfb0620c7ec0ceca344d848938930f477b2de9b4a3e5e77b1be7bd2d9f63200fd647dbb580db4dc726317321872e8f6f6d85b3daf32755a1989431158af6cf1443444b2bd8cbd5938419450adba274c26cc842a9875b3786dc76cb53e5b290f3c786d061b74fb8715ab3037fe50e7dbd995cc626fbaa75a26675fdcca87609d5d036df28a0cf1f34f299c7ad1a745b62e4c2b1aacdaa03eb58}
\pessHexLine{691a52bbbd85a041bcb7d3d136aa9dacd843dfc43e6dc52f37b4cc3e767336442126b28d4f802bf4fbe830b58754a16287928343a575a2fe83f5a0893eed92b736f0c5e32fdb2532d500d6a4c1e65d796fa2b3e5bdd2a561d9dcb7b6ef58a7f69e1343132fc7f2b2578dccdff2adaabd7405371ae446648108f9587d39cb17a65462e0a73aa1f6aadb548c772b57a78ff970b1d0d0be88854460df5808439bf1}
\pessHexLine{884148f1726572ef7c15437a79f7f1ac1b59151c153a09f24dd1ad2bec89b9e2b6f2e3efab4983d72d33fdc175789445e9c605d97d470559eb0e8571543727e8c06069aa5a7591d38545420516bb794e6ebedb5dc0e6012fe4be6f630571348979eed911c2537a7a6e74b29647f0b6dbb563a44a43571fff20a6644a3b097b508d69aeb922f6d3f1f2a8698a5f1981d4a376651cc8242b962f53c491198920e9}
\pessHexLine{1b0ad570c26bcefc4692ff0467987a3cef9b124ded502cd112d1b9b168e55b23ec99c72257f9b3f3525d04f932491c2f3e341394bb426469f8ad60e191510db864f9a22beffe0d5104cdbc266dadf5298b717fc34ba7ac5572ceea5aeec69e685063a7a48e7e8c3518a73baca85f593fff3435b8a3ee4e9538dd7e5912b7cbccb1610d77bfdb7db43759b7fdf0a145e44aed7cc35dddeab09e286ce6837a4c1d}
\pessHexLine{1d5d9d8503a665301f50341db8afc15cfdf0e3c6ca0685a95299ef56d5c0f6eb278f87e696ded32a505140b42184c64a8c8d285da1f3ab90eed7aacae4a2f56587fa0ee4da971eb613525db1d8a1fe197ee2c040c666bf1744fa3522cd6dd29c191836c4ad34215f85f44310fefb1f07ae78dc9efa39190d1a5d0eda00b8a41acc2f82e1c0ce07ad524f6e0fd0a8d99c218e3a30d7f50a94f89f6bc33935a38e}
\pessHexLine{ece739665cfe02d45cc417c82227fdbaffa0ef41b5db7ae0aa33efa1ab9513be95c7a2420a03f212c328261fac39aa230810fb7899ce8af9001528278a5e73f68ff5cc5ecf97f94aceb6a4842df44de2b68961b76689735fd81eee63f18a56d41f3ea4a1fcfd511db97ee29787d603764eecc08ff6cedde4f57ef7ce1c5e48ccdd85519367549970de09f8f23c87d1fee8da907ff3e6509e878424444b08b13e}
\pessHexLine{e31a0103bc8aa47ff2d87daa26d2efb7496db0e6a5c5f19652ec60b3846c1027f1a0e752efc00461a94673f893fa1b2f92ae18b77ee3edff504b0304140000000800000021004b369467e20d0000a82d00001c000000486973746f726963616c2f57696e646f7748616c7665732e6c65616ed55a5f6fe3c6117fd7a7d8bce4488796ff200fc5f91c20b6cf4880e67a89ff5c90834aacc8a5489b22252e29594e}
\pessHexLine{0b5cd322b8bcb505da3e1d0214059a7e82a2e85bfa4dfc493a33bb24971425d9c9a540918b2c2d77676667677ef367198d276996b3e74fcfcefaa7699145223b4a8bc497bdc878f269c193bc189fc1044f1c4799574479d784e358f0a47cdedbd97e879dcfd3ed90c701d3c499241a2c4a581e0a266eb897b3204aa25cb0023e79b660e3d417719f9dc3f3319f4896263d9cab67c522c8194f7c9645a3306752}
\pessHexLine{e412a62d90e2846779e41531cfd850b061942035590c610efc19cb7eef3c8c24f3d2c41359220d094ae9906e10f3119339cf853c80b9e34926a4143e3098894c4669e2f4b816661b9e79118e3139e6712cb2ed00c8a519ade319c7af483302214740910d0b7f04d2f04cf4a4a019a08bf124166391004ba4940ee368445f659f6deff4123e1672c24169a4eae77c22b21751e2a7f38f783c13b2974e04f0f7e0}
\pessHexLine{8fcf8ea2d12fe03932d60f9ede78207fb9417d50cf33c51cf9e9a10f418a2888bcc6a05afcf44678050ef7663c8bf83016eccb297bccee7ef7a75fb397cfc417224bd974c0bebc6097307cbe98882d78701a25397c651783fafbe5a0a66171987cc1eebefe23fbe293d467539b594318ba34877a3d5f04a84e384ed89f35a135fff90bbbb4d9e343c6d9a4bff7de103ef77b099c2ba8bdc8893a2e7bc1be3cef}
\pessHexLine{10e87cc02c0fc79bbcaf61a8fc01a403a5b2e77121816d96061150f56c76ddc1c84b4510aca7204895cf351dabda1167437b05d1304da5f808bda749991da5690c0c7a8c4501bb3edc454b0687ca0ab0e758e26a2ff281c9ddab3fbf0006d7f097dd7df33746bf87f4dbee603821ab10fea9b261eb4ab36aeb060efe2bdc1f30bf52ac89aae24d0c3b88c729af0877516b6d46699413dd1d66e9a3eb7b3cf3d9}
\pessHexLine{e5635862c30262183534a55668a1782d148cf67a932c9aa1c7c1e3341363f6c2bd45d37d80913c06521edb65872d91ce492454ca70018249f069f6f285635880ab4d68d0eb95ec61c42fbcdc0dd26c0ca8d5d20b90610d351c3614d4e47f41fcb7baf4b46d4d9570f5f16ca9f32aa5f5622e25787e0cdfb3397b494c1bb2378c7700d3860bd7e3524816262033080563dfff53ef3b4c1c530edcb93f3026a449}
\pessHexLine{bca05900a16ec0412ca753554ee9240ef77d1754e47ce8fbc721cffa10175c1c13531a265531563205ac279e2efe42512000d020ced53fe1ab0b43035aaa83403d11188f7b3552bd7c9626623cc917885fd5f129a877f529769d5ecba1f018adb6ad82ef6f19be511eb579f0e539d54abf6d281d225cceae0f4ce536393b3553a7e6e528f3a75340ec50ba082211fb2e9252d4d120da864a62d13a38001587c3}
\pessHexLine{5bb5bc96119d670d00b127071f687b69096b4868c81dde3aa1e7e0b1e1e10c30bdd8661fe68c3c782e4a5d5350870c6004c18e120f0cbf7e34433cc447387d1b330c505b36416406d56278563680f60a79431ce58b3e521710f3172c8595190b32312d44e22d901d0a490475e06709e886e275691e38c395d30277c6ac1003e69494d0745cb6d51cb8b4498f567881b1b4357769f9a5dd6577a0deb649c1d02f}
\pessHexLine{f7cb33308c0b4fe27ef64594433e132c44c9769f2c83cd1b8d804a992ea81909e6ac8906a934487d02a408a0602d4ab70c6b6fba606d15a7706ad03e8b6e0592ef20d9c16b2dd98b4ba21b43ee764321eb0d4ebcb7b0dba658486017f8df685ebef2829bc1018b31678df2d09cfd08a6dfac94170eb53cbe7a4d8863e82ab140cc73d3c085809c8851e9aca499f0b21f0bbdce90212985602fad673cefa302f4}
\pessHexLine{7286466ced126310686a0f0c413f8767b5615188bc31a26217900c3466015f2284530cefd70043197f16c44ef8b9835ee6823b3bc72966cd377d1ac8048f9dcfe043fd84357c281df8bfde3928b20c138da509cf8f61830ed004cb9c2b39f86402206ae11868300a82bbaf5e416eba6060bb510e60922f6cbb0f9501cdae15a6b0b753f1b4093cccf066f04060559b86e71b10164ec4c0579adb8cb82b81b58e}
\pessHexLine{c300b12a79a4885085060754e3e6f374a055a8c072cd463d6629f52ae5bbf68f1547fdc66cb44f5f51410f944ce9d382711acbdd11582d24f46d4957e5f791174191c6ac230500b0f0b6ccc5a11ee9ce676ffb7b87ad887fdbdfd7296e1c4d409c2650c3d31dcb7a7f8bac594ea1c0b6f6b78e6c7239f2269dc7edf67ae938ca1ba90994a855f43124768758d16310da2079afed1d67532c54eaada38047ec56}
\pessHexLine{a1e75e053c4512a4b16fb204bf866a325786ae8ec4c2edba9aaa6bf7f38c43098e4ea5d45f8ced3a45ecad282020ced69b788c5952926729c45fffe7fae992b87663acd2857ad6c56728c01b855291d5d6117c551551fb98f599eeaad3e948fcc012fa7bf4b9cf76548837ce5887c02dab2ba4bcd70af9ca10561800a645d83ae158cfe705243a7a43d443c1de066431e04166ff25cde648f9d3d37396064c70}
\pessHexLine{2fec61eef448b24cc8c887b23213a348e62273d81c810ed76622e6808542a5597381de25198f018c7d6cc7783130f71b2951a916770a18b1b2bc5428a784a694d9ba72ae6d87dcde6687dad175870264ee6bf9517ccb6a68f51eca245ddefde6dfdfff0bccfad55f3575389dbaba2d8bff6179b8ea27c7babd720215043140eeaa603dadf289761475b1e62208bfaab36085896adb4e2b237ee174eeb6395a97}
\pessHexLine{4fb2aa899e477dfce1524073e8ab2e993a90b402fb1a7f2b5de21ad85d1576d3001f5150a22d645132aa2b23b4085724221b2d1ed481a188765a241e369bfa1f2757c2230bf34aabb0ee5eff0102e4124861517e0dc77158aa7dab599d57a784415786e9fc1e945c48f8d3316bd4a53c9362c663b31f848107606894b1bdca0a24c2c3eb5733a7d97dc3a2338fc02d3d482080cfac85a3002508676c662421ba}
\pessHexLine{28a5cc19235722aabc434dbec18472c1c28551c962f8b5ca42578c5d103547f613986bf7f74beced9eb1c0197231263c56fbb965d60c21afadac4a0b6c46ba5fbf5b23bf36d2461c0085a93d67ca2d2c3aa20dba3b44477bfddde6697b987da66331e2b6422ff12b8146ab5dbdac4155cb81aa601c72d1545455db2a063ef6c1f4cf105f81df249d1431f54cdd26ebda1b944f53e883c2f296aa41de6de81c9d}
\pessHexLine{60d8fd6c583ac1984b0c9c1540dab4c7ae668e81494f0c3c5aae6f540f173623d9b45a37232c7bc27e549d8715d38951313d24ce55929cd00e4e34539d6e9c1c18e97839d51749879dd621e144552487ecc430443ce9e61257e19bc23f6a15094034a2109ef4550b4c8b81a75176fc1486af6c4355a343005fa71bea2b1026c956a0b402e796c8d4cbc10fec8cb51f4229434015f26424d6801f36a47636a9cf}
\pessHexLine{66ef6d40637e3f32878499a87e3837e7eeebdf1b2d382cf29647ccc8c2e1c81b0343160e710d76067132d66fa036c04cace1e02b1e5e221e19a70746a442d7721e88b9d2a899356f6888a3b9ab345425ca0d1fd5590c9ea16df41081090aa6fb43100f9a7eb1b5d4ede9ea0bb597953da45af2f0885c08b3e1f01413dba76647b7affabb6b01bc756351f6008e34abb5c95ca94aa596abb2977d75d8d9b8d7b8}
\pessHexLine{6c34a9ba2aa2ad1f933deb5aaaac19a9a06a6572127f377a78280a1c131ec075354de0b4c6cd69998a11e063cccee79127dc52c50d3552fd83d0c16bd8a85be6ac90609bc0d32686da7997fb779845b88c0336894aae219d774b67286b9dd2017a622ed16e6c5424a83e5d06d376677153b94a39cecefbebf1b6ddd2a92118fcb97c20a7a4d3b7d1a309a5130a273c2d335c85edcde5ba4d87fb31b0b3597276}
\pessHexLine{179cabfc1eb3ca66ac68522b63421504d6e23fc625027dc43bfcd2bc98418f5cf630b3a57b75d014a5da482d0015ed804fae3287ba4d07c7d2baff20f20308ca850c291dd0d06a5c0c992cc2ab410b06555ef3ff0e84e1a8400a8086643b6f877e09a47b3bd6defecf3a5bcce4681ad0282e5728bc1ca09b78dc7525d5baca541652062b03088f182814dcc8bc4332db417512fae80766a16fe1ae01ed35c2a4}
\pessHexLine{ddadedcca5ff5a78f100345889feba90784a29893b5a01fc359eecedb866bf60ab595d98c4dab163073650497271f968dd5547537deb2e391439d211d8302dde7f80508ab2718fd1c469fcd38dd5abb05bc9335a79a3a1facd0a3bf049d9ee9f3e823c5ddd71d421ed7ad3c508aab18bcc9126b31447464e78ad2f238fd35064006d302e32c060d5712b2f0db77d3111898f6122e643110381aa2587be38849a}
\pessHexLine{dc0bf11525c1241f0b3611d9b8d0ef0445925e214ae7897e0d49505f0dd3d44c407e7cc465846573e5f3d457d1f9d8864626a6ad96a59b98efbecba46e5252ebeb1dd5b6a40c89be3af4d0863ffbfadd1c1260056f60bc9af3dd37bf5df7788eda04d9f2148a613c3763a7e8d5a088ee0768112e3c2def9d549fe4eedbefe01fc4e2bb6fffe104f071a07b700135b074d0c45d48c0ce7ac868d1bdac1939a144}
\pessHexLine{1420abf99ff0ea285078908bec33a57da329deab7aa3e6eb787dc39ccef0e53666e9836ba23fc4116b6511636fb874208a04b266c85dae070cc935134ba53446a2b439464198fbfb2a7294bc18d4eaecdec88e96aa8fb229a44ea026ebdc47a10eedde31cfedcad1bb70944a9daab4695e5be8fe6c2b1934b3a5ce668191408d05970576d6ebb6ff7d33a9d5af1b2c67539d999426f096b3296d2a1aeea8b71f}
\pessHexLine{80bb43e9f8c166fba9af09ccfb00f51ed44f554c36af0fd6bdee57d92236c78eebf7e97eba2ab76e4bff20251ed3fd08eeef21ef34d6051ff01437e52b24988d59065228e6d736c496d509e6a0f64b1578ab0a65f515877a8d4d3781701c6cc97cdfab7c970833419d254259581b9cba47317e1b7b578ca4be94d7a99c8b3df0657b3b26cba878340532df6882f460d53bbeff05504b03041400000008000000}
\pessHexLine{210096cc51a8e9080000bc1800001d000000486973746f726963616c2f57696e646f774d6f64756c61722e6c65616eb558cd8fdbc615bfebaf78bd91bb32f72bcd6163b5a877d77011db71cc3502c458132372b41c989ca186e44a4251c00882c0b91505da9e8af460a02dd07b7b4eff13fd257d6f66f82189ebb51b447b5851f3deef7d7f0c455e285dc12351564a8b9865c15742266a71ce65c947e296d330}
\pessHexLine{6759361a1ddcfb057ca1c5b5902c835c2575c6343cbb08436015542907212bae739e08567188eb29bfa795aa60aa6a998c6121aa94c8464cc7a9b8e109c42ae59acb0a32a55ed705145ae4a2c2a3002e535102ea93f11c0958259444f27c2a242f0d88644408b2ceb951153116f7f832e66589382ae649ad39309918cd1c75c19204e5a6e23a75b4a31ead3502a51475c5894ff332555912c06f2ba84b142c15}
\pessHexLine{38114ab338433def1da026392f0b1673e38be0192bb8b67e7b627d3452059750c6f82f8107e2fa0b2460e8e1d21e9c31ad57670a353843d12cae1ea8655864a282b06253815f56cfb49a898cc3e75c4b9e9dab9c090926660f9a2fbfc9ae3166559a3f660b78b49a6a915c2c795c93e7ac9c2f6b26ab3a7f21c54ce93c54d90dd7d0b2916c550ae368b20345aa59d04b0567cc992a2b30365e6a9670359bd9a7}
\pessHexLine{0d5b7b3e30ca818781838497b13f2a7915a9c2c8c9d9f2398fcf798189f1c9e1e1e1d6d923ce7435e5ac2ae1f8d07c46a31ba6059ba22b7e97c31c4e61fded9f7e0f2f9ff2afb95630bf1a257cd6050ebc1c424be4c3e9049c8ee4df38c5a063007bb4c7af721fc29154d2a68011437825a53f780c911ea21939acbffb2362bef3c16bd1bd94be1eadbf7f17d2c3137c08ef1bc4d3c908e0a9c93f534728bd0d}
\pessHexLine{4ce0a0c93b48eacd6a090226bf22610221be468d61eebb93884ea62b4c414c12820c321e95751cc3918f32006d452d3ca4d00b7889562db0f496cf5481461b9f3a399308665ae5988a92e9d5735eaa5ac7fc015569194ccd8f51d171e5579f3991e9132bc7ebbc860ef647033ed3a8ef4ff298e75c333f9dcc7d60d636542098a90c4b1d2bc9dbceb2c008dd6618999cb861994886355aaef0c727ac7c8dbffe}
\pessHexLine{f72fee1b6a015802855566b90a8e60fdfddfe8cb31acdffe1dbc05c726826d22ac7314460401cae8620693019ae34d9ad1081b0e167e8e4d476b1e57925acbffeb362fa582983b1f9a4065bc820bcafc21cfd850aedfbe59aec6f0e3bf9c871a22f40a49bf08545d6160036b0b8645e51c0ffdc9a16f1d717cbafef6affec109fae71d5036920d0d1bc99eae50525262330725337a20b512734456ba1fd2844c}
\pessHexLine{7cfb468cc9b884f27f0277a4bd635d34a4a2f59caba1d3c6d30029c301906240b78a22c148a1cb08e2430ba2458badbc6a55f020661addd7644f8be9253830a9a5478620f1834a3359a2262d4a995310e1fe8e62c88e0aaffffc1f1b2d471d3bea61c1c413773ce49e73fa71a3641b304511babdd45c0c27cde8786a876dbf7f1a561a39094601436879d1a2735b399861efed7d9193b1c3eefc64205a103720}
\pessHexLine{77a447ae7e06601080ba2116c0b813ddf410277d8cffc63bddc49e5d2140ac6459e93ac651884f3ffe1b5851642bda1624092feb82f626a32a1e6258701661fda453a7bd25bfdb891b48a8b7455afff08f54f271fa9aafd63ffcd39dc52993d79cda5acdb7e6c6693b35b072eea4c0ad87901b91e82a3725b1fb2568b2dd13020383295c56e33bceafb620dde8980ed981deb2c783980985a1f1091612ae0fc0}
\pessHexLine{7044636e99f0c6361894e20f4d8aab8a6517763ff30611ddd2fa395f35d96e1cb3ec06007a68ab6b9369be9d7bd31559887b20260f55be6979e78d2536cad89b6c81475857b61b469428d14c68dc9c2288fc8fcf0a03e3d8501245292dbab13cef8eec2fc3d6db82730b6c63bff3aa1fd032641447e33ed0a492636524bb36bd379a5bb66cc47f7033c3d64ba223b3d9d81df5067762df3ce334ba66fe966be2}
\pessHexLine{d6355ecc45762e6e22b441cc66f42fafb38e13a378783f44eb7138e1999e651d942bb17313e5879f5906bb4d142a5b49950b1ce65ede5b307fb997ef1fc17e7fff357d2fc0c516ef37f9f011dd872e058e553c47f13b8d6890d91e5586cd2a3515b8286fa8833b34ed7cd5192bcc7ab9c36e5872dfb063ff543a29b7776683b1a374434cebdfd022d63fde874fbb4547bbe1fa93d71c3cf9a845e722f84ae9d7}
\pessHexLine{66a683e7dd1620b3cbec85260e66eebc375c96fa39c7db5139a71645778853d2ffc00bcda1df2179b7c5d510ee7bb7c4d6caf01cdefe7b85e1877632676f48775267b00b34781b91f9d997b39f63e7fab86d694a3fef04d1bc912891e7b6b988f62216665ab3496c78c94cb8a9db2cb011b7cf56a6e9745b725dbd59b9ac43264dadef703c0e2c288b366923f7b7dd05d329de4daccce0686c63bf8b635f5038}
\pessHexLine{8c26257bbb181d47b9920acf11f1183c6a956c891d73564110d86e5bcb196d902e895c4bf4fdbbf0ac721da63657893b406947b07dad4eae3105373adbf12b2f3f38f1dbb66269cca4e8d1c191e9dd0ec0a41b65a8929c0641b550c8b0d8c6c82a7ab7e0de2c78696e4684b90fb638f75df2da8b7d8020c84558ce32b22ae1b148f8c690da1254c66ceb3d8697c699a2d431f8a4faf1debc69715e670650b563}
\pessHexLine{5f1d6e060d9d6b4004f3e91ef6447a7ce51d1d9c986f6df1537987e6c9f16dd4ed211adb3b351eee282ea9145f9d401390bd1387eb8ae56538b67c3890a956c845387faf5a80c70ec0d86a1b827b7d915eb643bcf531bfdbc70df08b9e133fd923118dbdb83bb32cc6b4b432addafbc77e931d1f2ec97d68cb8e7a9a13274b92f1fabb3f1823708dbfeeba974927d7b01d93b1128b2531fb73ff66f842d3f5ac}
\pessHexLine{8dad65b2263988c6b01d90172d0861f4336513ee20f45da6853d17d93dce6bd9dcfe447b9236049acf84e4d4b436dad198eebbcdb6b5fee60d1a6c78e0d751b3f3cb8c9a3bbd0b36adf4251ad9cb07badc76a659c55ceede62e8e3e6426d6aa7b39ade3c93f3b613df37f93aef194b41c3601963b54bd148325c9bca6abbdd8ecd6bb5166ccf3b31ae9c1c916a52e93c92753eeea0b0d774d6cdb5a928b26ab0}
\pessHexLine{1e3b36a9a4e4d73bbd3eeaf248778eda74d3408943b7c8ab59d44b706aee14254f9e4e4efc9d4cef891e0edde3786c1c3da6fb7940f16834a79ee61d1a3550bbb96faed176a16e56195b816452033b1a711c74b7bd45ff1f504b03041400000008000000210098d91749e70700008f1500001e000000486973746f726963616c2f57696e646f774f726967696e616c2e6c65616edd584d6fdcc619beefaf7873}
\pessHexLine{3269ad28699d36806cb5b015152e10d9ae778100116462969c5db22639dc1952bb9b22400e41e0e4d406c831485118680bf4de7b7ecafe923ef3c10fc9dab5122097ca86c49d79bfe6fd78e6e1a6792964454f53550999462c0b3e4d8b582ccf455c674c0e0607fb1fd024e1a4d279c1634a8bb2aea84ab8903ca79990fa99fef4f2f1e93945f594ef4b212a62d91cd6aa240fac2ecbf980af785457a9286023}
\pessHexLine{caea982b923cae231eef9792cfd215e5ace2326559fa393372ac88294a989c43547b8944c2252faa81e42c56547209ff39829aae692aaa8432b1dc375a493a4ff6f92ae24a91aaa7a51473c97215d0fec1a04030aa6411a71767e371f082c18e3df37399ced382650351f28254843f313d49e7cf21c1901e65374e9994eb539c9fc6159ba6595aad5f48314b334ea72287e5ea89588d4bacd3c7bc50fc495ad8}
\pessHexLine{87c74d563e614b7aba9eca343e6b92624d9b602692c55ccc66f6932b04f5e26c6aa378158ad2a42a67ab973cfa9897c8c28787878737f69e7226ab296795a2a38f0ef5cf6050caf40a096f6bb9e4485a15c2438abcd15fa0480b3aa6cd57df7f4117cff8675c0a5a5c9297e458cd37dfbc2d7cf2189eff800316b4f9fa3bc8bec5da0a6be74cbda6dca7e301e1c7b3c6793cae73f266357ac0e9e574f23bf26c}
\pessHexLine{03bcc4fa022bcc0f6256b18b34b862d9e5073eadf4c3f16738372d7c3a3126376ffe96e2d71b6a024658ab21e2495bc1e313740684e5922e365fffd5a50db542d75563915d71a90dd73c8c98aa862a11cbdb82db1d1d449dbf26b25b4c30f2783ee5f11f8b98af74a4a97fdc6acda4c8c9fa08af788446d312ec12c6ea6226b2b83d225a19752513b33b177c602950751ee6ac1cf63ea221314eda0a2bcb6c4d}
\pessHexLine{bdad48147349729661332d2ad435a510cf09bbe2945c217493714a1f8d741257010608dd57ad2985d474adf3a533de099e1c61e3a7ff0225f2922e924bfbc9dabbd7133bb4452191f33933d9721af72e078398cf1a48d0ede75acfd34937cf5bdaad4db5a9f8ee6a0d068528224c698dd1c5c06a97502819fc9257340def5f6bf8db9c8edb9012fd78847118fbb6fcc93916c68f46af5c289ff0628eb1d4a53e}
\pessHexLine{d61db20404bcb088772dd89be2889dbc77c73e9090f616c7270be7af49d9ed16c6840093735f23f93e3dce32b2279fd6f19c030fa61ca869e0b564710c33a528e14623c743b32c79554b0dfd254b2530b850b82b008533008b7aad0808231c70368d6a513fe7b9906ba8017a395a11ba75018f0d8cc37224646c51b9412196656113dacfa94752627181a4172e2bb7166877718c628601cb75235ddf6ff792bc}
\pessHexLine{d765e11447c255e4d9e88252289df6a4f483a356e3cc59b34da6cfc49aaad850376fbe5cad87f4d37fbc3e96ad8323da7cf377babe3602e6fd53abdc827ed0b806800d206d014b18bb21aed3791688bac2780416b2c953985508fb2787bef66d431e1d6fbefac13f788008df02962273d336aaadd859f0a990af9fe81c691815d9ba10392e78ca8dfa7dcf1b9b87bd971cc4432d40443c6ff44aef7eef1fb84d}
\pessHexLine{dff77b06c7fae67616a7299a0453efe57bae9550b97187fbb1c1165164fac3f6bafedcaa6a79764fcb779387c6753bb2f3d16290dbe27a6be7406bbb5d6b58f85cdc2db29189cda864a017b77b429290a9aad0d5ea5cc147a31a09556d8b922b514bdd3cd734838cb7a14a85e192067003957ecee9c4a6dce629344ba1fdd7e908a3a3403d997c5e2ae8fce67ebe77e42e0a7703ca2ea50fcdbde74c8a525d3e}
\pessHexLine{6c6f1390c562cedb810a4d437b3dbc95c4fd5fdedf5b2c99890ced6f7d2b63bfe0b4f9f15fbf0f87cdffcd8fffb657a2bd6e5720ac2c36aef4613abba1358933d94b1ba5744822ad26cc26051f26aff95ac16823d758e32bd04f2da439083018e403e238a4610e20777f46f953e4dd737400a4a1b71a42c7f7870e35bc1b9450b31283327ea0d6791e549215c88a89a5f9b04565e4fb6d0ab69dd8c6ae4f3cb2}
\pessHexLine{82f6682d450e960d9884b9280482ed1524d49bba2a58d64d8c20dbf4a2c72e5b349ee8c6eae34d0b38b6e40dea1805dba263cc34794766dd34c4d835a78918c1c4864042b0a7043f7468a4af7b0c41400a3e37add2c8eae6e7fa9232f20d284e9c970c57ab7e6de847a4399593b311ed929e68e9c91d6d2fd3182f22de69737dc2cf69e7e7b4c3ec89035ac3e018d52a2de694d75998f150ff113377542cccaa}
\pessHexLine{e690de3356053a5b4d1e4efb993653ef223028d0df345c74870324e51deb7dfe34ce412e02347d5d1aae48de6177b0b0efe9c17b3c4deee889c92899a48097ddee3eec9dba67c5bc33b6f11af906e06c72baaea53dac6d3baabd6bc7b4d78cf5ce48adf4a493de1a926d8377b7ab9e9d5eb7f8e6e48dd51d646062cfea90bf1334ab65ad123b6dacd2fdb2f9f61f76b4bb466e5f3c94cd6b0b11f6addf628443}
\pessHexLine{8911584477c95812e1ee93063f9806107569fc29cba29f0352f90a6ff811def1bb6f3decb720bc884b01b01e129b69d6ab39b4aa58113319bb6f51f60156f1c07deb5132050afc4ce086c33115d7845aebc4a0d9329ddaaf4cf04ee8bece00efd6bb1667af73671d496822f985ccf957a3c016300dada7fc3dc4d8b372a136a4c99dfb9855a65496d35de4c37e6c0d0570a8fd7f49a8df4fa67f7b1f24523fbe}
\pessHexLine{f28e0e1e38eefceb52673b67608c6d71e911e13eedca7db7bab5a6b462ff15d036055ad46b1cf8371b24a9063dde93a0648926c3c31dbc410b8c5c7b7adb71be71e46eae3b50f091ffeec51082505987234d8106c087eddf3cfe0f504b030414000000080000002100ce8b2d3db9090000441a00001e000000486973746f726963616c2f57696e646f775265636f766572792e6c65616ea559cd6e1bc911becf}
\pessHexLine{53544e99d152b4ac2c7c90c100b423c701d66b4bb2b5c21a32b739d3143b9a3f4ecf88a204038ed758ac6f418020a760832087e4118cdc92fb3e049f245f75f70c6724ca2b6f2458e4747755d77f7d3556499e15253d56bacc0a158ab8ff954aa36c7e2045114e1faa22ac54e97977367f41fbf24c165a8d6349850c333c2c289b904849a5bf9761a9ce244d453cd99c67454493224b48951a67b58a2ad9a7a1}
\pessHexLine{1766498e472d231251c4df2802a748169454baa4b1249d552976f1cfdc8093594a591856b9c2778d6bb242f7bde7538903a92e8b0a17e348a5a5a612ab5a2492aa549582c54b491a39c36c0a6629ae28441a4ef902af30fa808ca5d4465fd26121ca70daa727a23855e98991e44cc42a12e61a514892e779ac4255c60b2f1705ae2b65a12e20dd786124702adde70755905ea4f8a29586101a37310b2d99b284}
\pessHexLine{5136ef785a96a32c37ec1371be2fc3dfc8bc9cd2f6d6d6969782bdce4528e9d9eec141ff99c865611db4ef5ce065b94c21373e227aa04e9ee2846023d98dbd4aa465950c13c83c817fcd356ef15961c5682d3d16914804dc67fdbf7b2ec38af72db3d6f5bb85d01534692d3d57e1a98482ada52b5114670830448b2ee104497e4a3bb47cf7e7001f8f545a2e72ac3d50e5a10c29c5e2c0a37abd9f4d7667953a}
\pessHexLine{231f0be46fbf4a8380963ffcd39ec62e967beea1ccf86152a534a2c1afa998c49d87e50ffff2bc335128c1917c39a43d3a8200cf71cbc66b7a590b323ca6975f66a94cf272611eea8dbdd6f7a363ba1c5b255e7b5e9aa51ce15569384772423044824763615fe2e0112ddf7f4b47acf10b17a3475651e780bd47cfa1cd13a135bca365718620b49a5fe2101194832e3b83fafcc3588ad419b8dfbaee001f0855}
\pessHexLine{43a3d2b34f22eaeb459218ca584eca11c86f4bcb6739a7dcc5853a99fe4cfa950c89c847a816bf641ec83058bec8f47df664b3ad932a5ebfff9afc5bdd9bc0e02483753e443a69e908c9476aecd09096dffd899eda9cad23768c88f4cb26a28d70b58f7d13b6a521b3697260927a18d07fff420d031b09b12ca9626d6c4d7a98a1f4a18c465462d3f791c7e517f00b55419f4525bf136528048bafb800fb8514}
\pessHexLine{d17384796c8903fc3882158bbe33f85acd9b2a6fb5de33e2df4677d602d5198e886354259fd3ef94d3ef9a2d4f0308b6ee6e95e2897c0171eb9b97efdee29639bcd92cad2c77d5f23694fd3db6ef2dadef046761731696efcefb776983e6aa9c5a9be6b14825845325ec0ad19d3c3816e0cfb6e7a1d467854c1adb8d449ec78b9fa38851e35696b71a37de6267936f0dc8d79a8b20eac01c23eb84e8c0b65273}
\pessHexLine{62e5a04ec8ad1c44ee6775b0155ccdb135e6b14a72625acbcaf3922e383aa6223d817fae05c4055b9259b15c78a0e59bbfffb4fd992ac0df6d1ad008ec8b39bdbc91371ac4172a85a2a6aef6eb0272cc74281a8d0bc5048d7dd498f5f28a0b515a186660c9140fec0eeedee856ebcc26466fe3564b62f110c8be7f73da63094e97efffb66565f8fecd39553df6f7299d0f74c6c0c7ec540323c5a9e36114b889}
\pessHexLine{c7b7e7bd3603df513ad22c6f75aa4fcba63a2e8d759891ff53111ad0a68b343e1d72c1ee44e955e7330478ff0fdadef07f75e7f39de5bbbf06af56c1c621d04d4276b0cd46eb59b45a03143db24d0346983ac2d024c02837004932a13c1721f23cc3c9b9d272248b222b8029f8d73909e4416d6cfebe8a24f00995b620208e57a0a72db9bfbdb5c1bb9fdd756af977efdc737b86a8a5579ecd472e62a7825137}
\pessHexLine{eff2622c47f663522edfbe211ffd30cf34ec75a680627668cb726e2eddde727ec6c1342b92515a2538d63e60285894809c784e083dcde66d21ddeea02bf7866f6971412db9aec2f0f8984469cc6d15486a0dd0095279724da02dc310a2586e60cc8d52a58071e594c7934dfab24ac6b03c2612b49e48713a214a7e5b187f00719e30d20782872d19a54fb262ce409701be9b043c370458eff76957f044c09476}
\pessHexLine{bc80c409203ca60a0c1f864f6658d5b30c80f3a92c7a9e2af098bb8908f2f099b4914e95d261eed202e63ef134538f0474f4741fc7bc6f5615f61b944b199e7605a82f45f36781176694a803eea4826a321a39b5af3647dfdfde28375cad17394a90dd3646360ebff7390eec4b8c837a86f1d0af6178c8261b064d34e6959e8e42a1cb4e2822363914f9239b38979aa044aa984b41928fc6266bfca39dc190e1}
\pessHexLine{838da7c6d190903ae11b743cbe02f03387bf01d7e5d712693c03287f41876b30fd8b16743f6ce3fbc3e375188487d921171ec145d014bcaf9f6411cd202da3fec3ee92c6d2832c8bb90cd68b2cda5b8b2b7cdf6f19b46bd11746ebcf3a6b87ec8eb7c1f20ffffecf8780dba0ab8dbe9a90466384af53da3d0f11048fb2aa50b2e8e7453651107e8c0401885ebf29606ccd5065bdc2ee78bbec5f53caa05460c8}
\pessHexLine{7dc6f7edc9c5a149c7c331a8573d2f4bd02fdb5647427a79a1ce38eeebd865214625c6748d144d6e6bfc8b75c637166b2be5d72e150cb52e80165ac3ea63119f21edc712f74a3e01aebd09f24faee2ddb601ff3a956b15d1688628675ac62e0024811d64bcb67610c00e1cb7d2cd66ec948f628a336f3bfabf6b5eb808904cc7ebf778a070edb7adf7e06ea7992cbffba3dd6f8c34db19cc302b3025b7409e42}
\pessHexLine{19c5b779f4407593e9465cb8456c5e89b02520fa74ccbdaa4a27591c1989dcdd75c0eb2ac14d5934b2ef00263b03069aecd36bc1c718839780411f227a6379dee7fb0e66340af812ad206296a2cb77b88f41d3bb49e21e6a3242ae92bd2ecbd105ea49cf3880efec9b6018c9993dcb4466a5c7c77846ed7563776d5151118a006e9fd0e58f1fead275cb20c71ced069ba32b73ce3a33f9472d40f6e3877abee9}
\pessHexLine{e02a7fbc33c09605f69a8dfaf184d02e21023ab35d77c8508a9014159a6d6be6b375be67bad9aac58ab8d769bea819de54d8177736b5cc0bc4492167954cc305e3be589555842656e5dc6ff5ace234238bbfb65ff99bf7180d04f6956039cf9803a446942db86bafde09d60dd384184f14fc5e84dfec518e2d959e743aa8f12423c4cbf92739e9ffc9564beb0688ae43dbd3c4bc9e1fd61c593b4cccd70e13ad}
\pessHexLine{74be3e547cda4c7113ab9b668b2e0c766f9a3001705d5ac1e0d6f4b07a63d12a54c10d1345b7c85f9b2d56096822da0e157e3d55f8430b47ca8fa3703b30ac508f813d570646bf53eb9b4a588bc4325b87585baed7b1b981df1eae3b716550e284e600e9d8e0634a0e3ed12c8d093af3bc2de7b57cab796b35e97744e66aa3b8dab42347d1066a78603aa71de36bdd1959dd4c73f5edc03aa1812b57d9c36db9}
\pessHexLine{d1fbe7509b97126d31ecab47670f75dfd532c6bfa8fe090f898d8da6bad732c547de4534a61b41c78f809896b50cff6e0bba41167352da216cdae09ae9b46f28618b6662e5e2ea7912617ae3ff40fc0f504b030414000000080000002100636a29c90b090000871b000023000000486973746f726963616c2f57696e646f77536561726368436972637569742e6c65616e9d595b8fdc48157eef5f71785a3beb}
\pessHexLine{383379e0a127bd526749d887900d992c4c885a568d5dddaeb46fb1cb7d991009105ab14f2024c4e322c403fc0284785bfe49ff12cea92adb658f7b6692a769d7e5dcbf73a91169919712be1295cc4b11b2c4ffa5c8a27cfb4a846b2eab89d0fb2f9e9c9ffbcf99141b7ece5919c62ff932e1a1147936993cb8ff23984398c7bce49904a9ae4228cab016d287272c8ca10a631ed5098fe0a765bee12554921720}
\pessHexLine{2abc96c9324f68e7723f61f89d16ac14559e015b3191554830e650b19437944bbe427179e9c3ab1829b04d2ea20a7856a7bc4411b3d54448f52bcf2aa838926392277b58e6257012a6c8ab4a5c260d41a2c32165e51ae52a794a5c814de85eca91122ceb321355ac4454d2b0282a795541c4c33c2241ee3f986478b82a58c8b5b15eb08297da96da625f6a7b4cf28267680efc13c163b1faba2051f3b2d21b3f}
\pessHexLine{af5926eb749e168958a23f488966f145a975b196be621143c123d03c9eec7858ab7d8b7de3cac906edca48edf717f01aa6f06a5ff07b1fe0cd539149fc09178beef7ebc56492e51979a396ea52c49750c4ace2df6442825320810b387cfb67789ce7898b5fb4ceca3dae6e29122600327f263214ecc9bb5a6c603a83f7b848cb4feb8c3e15b9a78928a0501b22db1cd949f85206b8dddb0be456a0b9f58952ac}
\pessHexLine{e25b8ea4ac08d0739fd10974a4a0c0831a3667e8e08cef24ecce20c48b15c4a84e013b7874f60554080178d352f4e2059c21378cb2866695d6499f68f809443f20bd02a38a971b5e05849184159aaa314e2b6e9d2df3240273e60c58516078a3eb2a0ce6aa4e0304d50a43799958377710dc4d1202f47d04f4659287ebfb9160ab3c63890dd45a7bda43b048040bda42a1c29c407e11df694c5c8b208b8a53b7}
\pessHexLine{21d484ce6b3b8e9c0bf8df5f69e9aee18406870decf630fb02edb4dbfba7e0d09a5ad880432bdede7569ebe120e0ecbb8ebeecfab8cdcb8adf46c50ece3604ac00d89f01dfb15082720b3174862c02edc2514616a75e907f2c2bc522b851278bd52858185cde8d57cf55bea1a5e882c59959d6ec562f8fca730bd03e4e202286f76fb0c31d21b981ed9986519ea10fdf98739e49a50a90459947017d2d6e42eb}
\pessHexLine{590755455f6b433ab8fe7539fa920f8cb8354b63595cf2acc252a8f0d7266dbc2cadef71244e6728978395493ec39887daf589b45e7949b1091239128fa6ec8283b10ae7927e128f6dfba538e89f167d05c49dd14a41f81eeaa2a260823926c7f26ce46f20738b1637f2d7f9439ba30634752b363ad58599a506265e457cebb60110b30d57b9b43588f37a3a43baf5ad84b656147575a2dcc29b8696566fa14e}
\pessHexLine{8431cb56eaaa72b0d0d611f7d030fe430a5634d3ccc48c168a8e4d474fe341f5030ebff93b3479c488201a002134302ad3140243952423a25e7d04490b2b6007b78df4568cd82104816b64573c162d9cf79d3dd4b5ce204390cb63e8265b03c19f7ca042e83a18b0a74aa8cfe2d72209ed47463cfcfe2f6eaf4839085dc8d4d2858be2fc1a4ec8c466db171136c142eed54ef6f929ed955cd5447515219355ba}
\pessHexLine{8429ff04c883283a78d6a5c31704e436289d4ec01ab271401709cbae21ad95ddd9190e8dcc6ae377e4fac31ffe08c2a3f401c2ed00d6b20c0ce521c68e70d278ea098c8da222b141d9d1cf2d3dc440d662008d53ab5902d7b642c6ca74571c33219aa3838769558884d732f186765fa8db551d86484dc448c21469099c38decd051696eca4a1c3a2cb515a9fadb9e9705c767b70df3606d892013ad077b06fbe}
\pessHexLine{6ded48465532b0d3da04a48ba7175bc1bd86c36290430cda8ec5cf75e13703e11dac587b04efce6d738a42a667a75d4fc4dee1db3fc5da9536f8152ce7e50a8d8a9474cf41f44cbadeb9f61c321f9942e638853ccf339e16728f1f93a2141b921ebb5146bd652559862dfd149ef35f518860aaa5d1e7272245f92886e6cace87efffe9347313f61e3c6a6723bfcaeb32e4ed8500c741cc427ec63f3b7cffafbb}
\pessHexLine{f2fb122b70cba95d225a0da111a0aef4ecab86a7f9e8f0e4e841ee31ab70b29d9b8a4bb15b13abf109dcc728c1d93685395567c71ad2b45c3fc3c9160ad714ebbae939f5b7725def1205c81545bc2d09c50b4ebb083270aee0f0dddfc039f14eb0536aa85ae9436b19a809ff9aaa56ee18e8dae40f63a4022373a69f098c7ee7ca6f03ad9a1af69166ba0eed23d2007cb26910f33395c65e1005bd7aa4f25fee}
\pessHexLine{03339a51b2decdf4d9c17c463278dda4d652f6e2dda2abb308f94e620461dd8d31dd543db4a1ebf6aa30a6d7c66ac1b2cca97f6d9f1ebc9bad1b905858c569f81ceb3dd563c437c613d37e51ed41cbc4be21db9e43ee7e92af1e8273fae37beaab7a574a755f75db21bd86cc5dcc68e3b512c7552910d8addbf5f3c8b97ab96900d7756bf4dee49c34f5a1279f6b7695afa683e81963ddbd818d24002ca0fd2e}
\pessHexLine{a32f57d76798ccde37a4735bc86b026bdd8e389d2405ac9b26de1ecd29d0df8e69dd94532cda4b58c32378eb6fd09a08fdac032e4f30da8675d9b53204e654ea67afe58675dbb38c3237bdcc30452a817a2ab55e76de7a54c78cc8256a75632e715264b9d63a615b0d0fc079c9596242cc16658a1d94dbcb3c217ddd78fcf0dbfffef09f5ebbb38615cf78c91271458f286f91e5b0ff690b70aba06794eb17e4}
\pessHexLine{bba0d26a6aa8a31b84d07c3a9b9b983ea16ca03b230c17a5591f878a9edd1dd48ba63f6bb0e3a1b5bdd08bb081e1ef029a09300f79cd6c607569eb4197464f5b66101ccdb5473d7d65776d395e254a33149f469d8ff4fd48a726dae6eaa8044265513db888b835c98d56e8c63b8720f5e8ee8022fd284a7b6d9af1725750085386aadaf9e1df5a3cecee51227abbc2331e2a6f7dfa09efad383823e6295f31a2}
\pessHexLine{f5f9e9e1bb7f68332d1a602141a791f6d8638b67f505cd45a37a88537ea04d67de36436d448aa11b6dd7d746bd8f59eae8ef567af7d8fa5dc5392acad84ba77eef1fc9f5b35e00f5f2449722cd755379d1912335a36151b4313833a0d6b5ad7bab32217ca5d530f73c9586fb36b9f24f7d513dc31acb8f177123715e0894ebfda54eda1f70d4885a11bf2e5482731e0bf90b1ec2a56b5e66f49c4809d91abc5b}
\pessHexLine{5399ffab28489611de91964114bbc61e9fc456170a5b78bc2a9b09adb1a124104b1c5112b3df18516561ebb6379893bda1cf1a0bf22cbae59f42ff07504b0304140000000800000021004bb705860e0a00002c2100001b000000486973746f726963616c2f57696e646f77536d616c6c2e6c65616ecd595b6fdbc8157ed7af983e2d750923c95e3770e2056ad9bb099ab8b69922c0060e3122472277490e3d33}
\pessHexLine{b4ad1405fab028b67d2cd0c76281a240db5fd0f7fe14ff929e3333bc88ba58b914ad138012e79c33e7f2cdb98ce234e74291e7b1545cc4014ddc573c2c122a265caa4e6c56cf4f3dcf3da32abe61934590c4c12593bc1001939dcee3473f23668948204fd82349f121c854d02c88c88c0bc26e98589094a51c1ed3229c33e592d711232a124c463c093bb124b3f88e8564ca800384a194389bbbe41744b29c0a}
\pessHexLine{aa1801bde6ec11bb839d25913c01b124a25998304962253b01c7ad539681f8098f98804f248c0315f38cc2d6d7051331d052d820885018ecb7002d18bc0a22302224290f59e292478f3b194d99cc69c08c03ce69cec49b380bf9ad97d224e9f09c654406f008c9713cff152c53f0a2340b132ac46282a64c402b1aa8637ee781498a5c14345345faeb2c064b53cf987156a4a05be019e7550e2e893dfd75128b}
\pessHexLine{a0a8259cd33064e1e91d0b0ab4d0ec6be364f6c42892e78ba9886b32f24b263296784a14812a403f4fd1690c8a2dce059fc58931173ef399bb011792299fe75a584aef2e5970c2721591bd2f87c3d6da7346859a32aa2419c1ea70990002ac9870a55a24cc8de80d7bf192a917644613c93a5429114f0b08fbdb8483062416828545104f137665cd7cc969c844659a1b580799d56f99e0976c96b0a0b9d8219b}
\pessHexLine{9cede61195ec1b40da84175929c563888d861c517d3cbd0180c94d74e07f787d8cc0bca122a6a037f94d4aaec921b9ffe1cfbf256fcfb486e4faaad309d90c60ae8a9c38a959ef92c323b23f1cf69cb43feebedbb324b8c7eb38652dbadef8603cdadf37c43dedaf375c7c4f52cd2658c0452891c76b701decf73cc3d1e9e422bec123066701309beaa3b2f0039a0357083c5fc7104f72fffb3f196e872ebdfb}
\pessHexLine{16d041aee17584b4f73ffe2e1e9011b9ffc3df4848e22e789cc0d22b586a63cd9df2bb739e03b23420427244c6ef5214846ebad622cc8b4a7127c28f46ba875fcf502e79f6a06cb0596b92304502b43f8838970c3605ad3d0262a3b392e005c83ce3194b73b520ce653c8f209190c085e3cfeee099401288df33edc6fb9ffef11e916689a23574f73ffdb3da1ab4b49b4b96bdd6a808096deb600f7005ed6340}
\pessHexLine{6428dd5b08aa07c185f85f1f1e81c7d76ca67740efe8181a18404cfebe4daec1ea84e6bbc89dc60a295784be62544242a9538d6b8187d4db04ee0f4b20a267a60b101a6235213c4bf0cb0311fb6fc56bd76821dd25526ddcd7125d20917516c4253c0767417255ac4e413a66da39db03011231619248a24c93d237c4d6240d1fa2267d3ef3f3e6715b673c04367ae526acdae21a0fdc450d2903c0b48a95a563}
\pessHexLine{b5a32e4a2bfc29ead07219b0da2d40b6e687629ccd99ddc3275411f69414d90c3a83c6964f094fd99cd67aede18e907ddd9cdffa09f3cd63a6b4ca7b151d246c4bb84b3ab72a5f56ecd32dcc758e5f6193efc16b102937a48aba121dab53560b4ebe5e59c1949191f0b9818ca820521f2e581ca3d51053633bb411cbfba5901de57b57412726315182c7ed17edfd2e66663e5514f2381c8a480c2205c8c71d23}
\pessHexLine{d9a9a2b2c174c413c0be8a58246a168b44c3536bace2e07ba68edb8c5892039e49dd917014f3ef7f9592c6bd5d64f5816ebb9a7df2e5b87741fa1a6e64e7d26e18f7c74f9ef42edeedc197d170bf6761aa4535418aa9b6c6e8268ba02b22ce0e464169d3a40f224f93ee8d7f7ea075ec7657b53309fb296177c0850af85840a0f3d5ba9a8ddaafaa8fdd563c9c258cb5be6a50421eef8fbafda585feb897f647}
\pessHexLine{0798e5474d0d0dced3f220a745826086873e4068bc0b5d2ebec387d009561f8b71b7c11f95fc86d7a439697281a92b953d702887cfbc25e62fd6739bcdbc16ab6e97903983ee15da3ae87bb14a91b7513a8822f8ffc500348796ae53b6523a317c6c1b350257b57aa8565b73b463c3042b75bbf46c4b6f7482eeb0ed3e0e2d41046d37668e7258038fb4b9bd8afbb4912d714c020935be25be69578313cd7bea}
\pessHexLine{e2f1d1258b388ee985d3c3fb1ffed2ed797da7d1f8da97970c8612790de3a9d35647133cf6f024d806e5d4f57090b3d2cbfe05bc5176c629b6921b7b8f8ff5c8ff79df62e00fd3332871623abb56370e129c80c5c9497c8347309ecdcad3d93e4f5d37cd8501e98673e8aff27c7c9d3bd1b52d6cd5b3529e2ca6c439aef10fae20c700861fc9bc605296f12327dd0d0b8e3e42757f530182bc5d221cbc8401d9}
\pessHexLine{4d59eaa734afbf084c9503ed07d45ddd7254fb4a173be878fff8572db4aebcdf0da2ef06629694c5775aa66abd567acd52349c8653f1ae761e114d8f235d8904c82690358e8983fe3a866d2b07eab90f581a53e0124f1b431a6d555583b636171c2f69f0022717787dc3de40a6d4d711286815e0ee08463f03dae648b15694cf0b95171b24c127805c8cf9a78203befe845e6ca5921ba9413bd3998b2d69bd8e}
\pessHexLine{e9acd1feae9f7e9c9540398de1bd6bbb156756643a40e4e82b08b309bc0e983b2abb3b7beaea2ae913bfbb8380f14322200340fcd752d9735deea3dd122b748bbda1b2172dcd9c192bbc26c3e944bbabf2506bfeb5ed86b32c689314489d87475bb2e7892e0975cba96f812a850562f7736f643d4f487933837dc8211ed49deb57791608e8587a1f92c11cf038170d974b6d4003898d82db00e387c070d50cb0}
\pessHexLine{e073baa8d7c4b9d9adb2166cd4e9cf4f7908c90772860c6a6b1557005ec09814a553eaae118b44c6b38ccd2d84d7af69e062e0d19f1917a99f15789fe60c6ba0ec23f411eca881655c86ba968219c4c54fbe9e98cba5fcc3ea998ff50ca56c1fd64ae9f2c3a47bba5aae486cf4c03a974d120a7916a252de1e473c0e986b9a97cb22f30393bf5b47d548c81b771bebb376b031fbd76290f6532bc9d834c1f5d5}
\pessHexLine{69cf6b947242689e43218f72e30bfb12ac0e200acb9c637b9f6af9edc923cf9e7e554d79d59f0ff5cbb77402b46d1c4fec656d9e43d31ef0f29283bbaef65abfdae9d33cd31ff547c3c60c66dbec9683ecfdc5deea5066272aebd72ee86859eca0a9e5d9572bf35130403507898401694f7747d8ceeab9330561ed37e3ee55a70e570df0db724c80f490716c2bb74e1b7e458f95aafed76d0ec89b24685e9dd5}
\pessHexLine{34f5d26050d728e76362fa19435a49faac25a0424a5db4da73bb2c10d0ff6bf337e8d99a21b79697fa847696d05c0e9dfa6d5ec8c8d0430701a69b425476f325da9b1d22a4690247c5f49af505f7c30352233573a863db46ea99e0a9f1b76f7eacb4ed6b00335273d2adefd8776a0ac78d86a3758b545f0b692998ef6ee1780388aecab945778cd05976b72edb6b9976a290f2aa599a6638226f305e61d7fe35}
\pessHexLine{e72a87948bc5fef0086dfda439647946a8603a3a58f98d02ff1ab63d904b96755d2d3b4f6cb171c6bdf22ee2c30b0eaab3351d0e1e2cf2373429d8fad48b2e64907835d0340540bd4da417cbdcacd10b5887d1b57290bd7379ba5a2166cb35a0c4eb55b955351437c9fc017ac0e6e2a5ead6b8dc797873401d0ed71db06fc3effdff01504b030414000000080000002100c5b7fae5fd080000871900001d0000}
\pessHexLine{00486973746f726963616c2f57696e646f775469636b6574732e6c65616eb559dd6ee44815bef7531caeb0c1d39901ae3a0429b39a1548ecce42460c52142cb75d8e2bf1df94cb9deede5d69b5ac56c3157f425cadf6860b7802eee14dfa49f84e55d96d77779219018a346dbbaaceef77be3a5523cba6569a7e2a5b5d2b99c4c5ecb5acd2faee858adb4e094fdaf14f5e5c5ccc5ec58b42bcae557a216295e4}
\pessHexLine{9e77f2e43bf4419d0b252a1d525795c22c4a496aa1622deb8ab44c6e856e29aef0b54a4523f04fa549e1494b9ed252562b2faed694c90a0b29a9cb4689b6859c384df9895291d4a95033685b42f2b520a8c2ca5853019d9aea4af4933d2574a730a8738185ad6483ee60f529b57557a5150b8c8ba2bec38f5a48ad62258b35956c42db25792f48b4337a72e2557129da264e840dc2277123948dd12beb9b57c3}
\pessHexLine{296a13fca4f45c5ebf6cd8f95ab9815f7471a5bbf2bc6c0a9921c2262c36822f5622e9ccfb486a1ff925cce280d3a7e734a757eb467cef73bafc50561a8f747e45971fc3ebb2d16b7ef9748149dbaffef2b9e7c58b85124bb2d65d18cbfd41443011313f23bc91df1a733e881b3a0fe8df7f75e63d8f5bd9d2b9e75575c549e9b4b12715994beb858e912fbf81f073da7efd277a5ed74540fe86b58dd443281b}
\pessHexLine{f725f47944aaab801589ac971775a7d83cabffa358dd5213d066f66cb68c0bfcfe804ec8ffa5002adb3740e1c4ce3904069ed728b9642b90ed5a89d259165590fe8e96c12402b0901fb19af1ba8b37e48f1d6c6813d0d9c194f7f123802323e339f08b35c7e28e2e47aac2a98e2895cbfd4f75c6f1084d50caae885a5164918dcec7b19e25a806385f55e29aa2e0caf3f6e252c640ff415ce664bf4fbc669f9f}
\pessHexLine{0d9676555617a999776acc76309ab55d1935aa4e237ebbc2cc169c818244495d8e92116ebffe0396b4429b15f08ce7e6f152504efe0d4c3840629f1b227ffbf68fc4b99b00337cff94dcd88404bd6f463e5699b8183be3426e50c711fe26926ce4a2a97f793872290197e9fe4312ab34828065d8c7c97c01c58555cb79136f22fc84fc8832e65888559c6842604c4ec95faceda7a8447039afa3e8444d8d74fd}
\pessHexLine{7a7e8628cd2af1dde05891c649221a0d67deb142798cf33d0e1983f7004460c9441cc3919ff397eddbdfd22a6c6885206bd5893e8fcf4e7e44dbdffd0d1852b722fdc8206eb011c9d9875f0f3d0712bceed1e6cc5a3ad8d350deb8a2aa3b8d50bc16f23a677bcb2bde2b720cc64d83cce533d07ed5220b3b68e3435a979cfd0b276f67a8937a14f30ed9e623679c53cbcf90776d12ebe4f7aede5f2287f561ad}
\pessHexLine{9d82ec5a91ca8a536ca75ad5746330f9f8bc0d45a7041489762fbff4e3d39f18830eb9348b65710f63ec65fa6c9ce7a15a27080b498e20c98aa1a6a2a7248a563ccabf8141ce0f81a0292a34bf8fb9ad1986ae47437b08b11372c37bef86c5ef3b26fa7f7977e6e41fe5e1dee5110b0f56ef08794ab0686200a2562bb9b8324bdf0b22134f06801015b2425ba2f3a37463db26832b5fa503605e36a6c5f19f4b}
\pessHexLine{fd2b91d002defa2b1e358ef1cc553093ed455d8a639d06baa0a27d54a0b6ed8fa336de4ab4997b7f1bb27dfb7b92e1b49319bba052234c1ea55625e2f4257acec7cc3acab30713ad4163001d58e2f00475be6d86999867cf028b2f18280ecbd71919b588eca396ae7903180c3a62b82d6dd3429bcaff02fcde856cd1eacc68e88cecee6c8de5f52de63ce0cd842ffa6042d4c68a5a0f901f31a59b16d6b760dc}
\pessHexLine{3fa3abef12f1337d8c61c70c07daaf6f5910da6f3dbcfdeb9f8e03960683cc6933d03f53375b16c92c9bb1e2db60f6ccd898e4cce6268ad304f4d0757b9dd966967689a92481401c66ed8e6b88277d66724767b6c2e8525c8d247c46261a2b1ee60ab7c18ff0c1780d2750c3d8c8529970423d8fa19949d56a3ea541f1cf25770d47d26d88dcbd7aace8f28a953cf57a8be6f355cb5f76d256ad19f4ad49c17c}
\pessHexLine{1ef1f8eac8aed12f413451e9ed0376ece3ce628c0f6273ebfa7afbf6edaac5346cac6f3a6181b7341f437e04009707e89b4fac46627670c209ab33b1e2019704382c8b2103883ef49bcfdcd051cd33658ef15152eb6309b4048ba9dcb9b1ac98ba5656d72c2f3875ed5d860e75c9b0c302e7d3725880867279151ca4deae74b3fbf80f8b024c0289dfc752affeb7fcc944b58baecf899dd5d98790c69e4983d4}
\pessHexLine{5d391bfe0c82e3d4642d33207967e38ea0659f918e13d2435e5939b9d4aea3c1ae703f7519977afa1a47187a35f86b87b57aa16368dc7efb7719e672fbed3f78045a461de7b07a68e1c6c5634bdc66df04ba1465c4c10635292b7742f191f9b3f1300aad00bbb91bd0759477c6db9d6d37617ee36cdbd7d1d390614a61acbfb17d732f66e407671cb523ccf7816cedebe0454f60d16e608fc14e9e3ca157395f}
\pessHexLine{022925b0822f6e08873d7ba9c3574b15c518b5974e78280a610bbace4637509e6b1bc48af3880d84da375dcc374131dfc3e82e35d69635f312bacae0377a66f4ba9b26b4556be3b787039a9668dec8b5905957ec2e88f8ea0a98867d6ca7b92eea11ded488fb9d6c452494c2acf7dc7f7bc8bf0fc613be1cb3185e8da6acfb7df64ea1e3832153cc06a0475f8fdfb9d3e6a0ccb75f7d83c00c804e0af49a7c47}
\pessHexLine{c88da0d0e80d3132ad0f3792dd7b07f40daff96f5ae5a17b6f7a4ffbe387b57304ed5598af1cb44d687a0e364303e536e1c805acb8b285639430b3b31634fc219cda8c0f21bbc351343a54b8ab177fc3ee3ec5745e650d73c5929dbaf2e0b6da943bc8de1a5688084c3ebceeddfcf4b73abd2a1127f96374dddf9fc8ec28553d18f8f15c77feb23d73664970742c59ac23bb31e6717b84449b116bf675cffd8c}
\pessHexLine{d4823bae42647a0c4bde128cdab5238c0dcb0dae9c333638ee20634ee17dd0ed1664fa92210fbc01f53a5d86108e60dc9ef6e66531c7015e99761086990fae1754567cce9d8071d3f27a0eb404ce308bcbccd6a90cc9c5e9ec61485b131d462c24b3b0aa7b6fc7b74d59689312967c0304cf87490c28f73c90ed7d118a6c84ee4157b02fc68272b769191619f62b7f74a0c44cfc58251babc46014e8b1db0673}
\pessHexLine{485c243cc4508a7ae886e312dba16af0bf6fa4fcfefec5f834e8f20741c74f5cdcc61a23da7559f692d9063eca6f421eeb59ae3fe7ba298cf988479afa8eddb33f99de7ef9c5c4f3717837130072e5308b68cf1340f27dff85f01f504b030414000000080000002100205d50be3f060000141000001f000000486973746f726963616c2f57696e646f7756616c6964617465642e6c65616eb557cd6edb4610be}
\pessHexLine{eb2926372aa5e524287a50a0024e103705dae6cf7191048ab02297e6dae42ebdbbb424bb050a3428926b81a2a7223df4d03e41efed9bf8493ab3bba42887715a24b5614b9c9d9ddf6f7e28ca4a690b7785b14a8b8415a3af854cd5e2214fd409d7abc1607beb0a8427601290eb40485640ce8a6c6ba1743a821dd06c01892a2bcd8de129b034a56f90e005cd9d0626074ccf85d54caf889e8a94593e82bd9c03}
\pessHexLine{5f5685488485135610592809c6f20a2c37d680c03f1427d29ac39c674af301f27269b93660f1fe67da5957327dc4f5086ed39390071be60a59d5168c2af922e79a837057074a16688ed29a275692c9f9aa527860f01cad20bf8233dc8c606b7b2059c94dc5120ef7ef3c7a34bacf2aae7dc8f6bdf13c1da88aa303097ea4704b1cdc431686e135fee041cda4adcbfb1818a6bdb381b453621c32cc42977897a5}
\pessHexLine{0c3d0b523bfaf64472c431341dd223ce7492df163aa931429d83369d274c0b362f389c1dc318ce5ffcf42d3cfb8a3fe55ac1f114cef6e031ec633ec7b0b7aaf8553cdc15d2e257d89922a392bcacec8a1ecee6e1fe602095a4dcd7d6094e79066a21311fd1115f912438ffe14778faa54ae178081105b0a5de12769f273047ba4662c3346e0f603c81f96a009014cc1802287ee74b96581019e464c3cbef6119}
\pessHexLine{93aae544534e253815f928c9953288ae02ff5d1b0cc8b024e7c9d17b1816b5c845e2bdcae5696fb8fe1eadef8d276869c96c92afe10e0b6173247f0318330e934fdda7231032614924f4cb79031308feb8336fdf72e8fd71f706aac43477f227e4002f6081943e053366ffa3b3b9908748dfad65420e8d3e97875819e284934d78bea44be81cda0c21cd24df89739a96c38937b43773394349216ba72e69a713}
\pessHexLine{ef2c729fbffe7d19ebac387ffd07b2ea053c730ae254583ee3c7b3826716f2d899d86477662a9e4c2f8d84cb394f6746d532fda0e17041d8c487dac04574da813289c3470fc136681ad4c4e5f7b489eae9e4425cf53a940cdb10a83761644459c133277a0a98f47c13534eee7c35f3f7c9d3502feee0af3fc1d4736341df7482589014b7189ae12f85620ab5a1c69a8fccaa2cdbcb6be5310fea5db5b946ccdf}
\pessHexLine{1673eaad4de4dcc98efbdfa92a84c4cbef96318145c4c41e1006c2876cf966dedfdaaf7a00e167daff0088773916e5093234d121fd78e5627139a72fa2a50940b4118da10f47d45f8fc3163e6a6e9990546722ceb1cae8004d59b62dd59dcc5721a379fc361850850e0c7721588f9436f68f3b79d8efe6617fbae68e5c398f71e06ca2421ce444debf908fa265ed6443ea96b3a5f6cea3660b880c15a45205fc}
\pessHexLine{fdf37ada4ca8e79ad175df6d7d14bd1da8c08c6ef896ebe9ce6ab406c91ee427cdd847db8b4bf2fe989cd39730ec0ffbcd8b041277c240e91aeab1b1612869a04f11c68467e9d8ec8cf41cbd4db3d2e28406553b4692a4ae043a77f6a467297832852843fa930b395c77445f111512ee2c13dca27655ad052e69955699c0ec64d8ddce5ffd0ad7866194d77106f544f74e0fea604ae20a79c535385655b8bc55}
\pessHexLine{f8cde3b557030d0e5397718e43a25089db048d6532a189ea571852dd78d40c7019e21de82395dd39aec509444880e8c673896585d5e2b9f114c97178b08a1eb25a62b5606bc681b6f1e06a677b6b0b93ef2652cfd6493b6da1d4515d012b0e10bc362f6961ada5e4e422add088714e1d6d8d6daa76640add0d97dfd4efe822b428810588fb3416853039c7b5fda15bdab109b103dca80d540a9d5d0882bab721}
\pessHexLine{1312472f186e41653d9bbfdf881ba81079f660770fdb5bd1df220987d4fd74ffb14372d343dfb394bc94a4e8f4595705baa0254e77c8be7eb4463a2f8a16114e40819e5b82e28d6b57e9f4a3eb5e708998c4062632fb85db49d0f3003b342cacda10ad3b8357ed0bb5a05a45f748a375d2fc4fe4df502212862f029d3bb45634b1bf2809652012b7821c917256dc45015dbea82a186e09112553500fdc194f76}
\pessHexLine{86fee2f9abdf20babefdc9c7e3f317bf0c9fbb0084c2f3d5d5f30e316a13dd518229cf699bc075005fbd2cf613ac8ec358d394998180da59e8f78fc36671f04367733f733306a3831ff53bf974cbd7a737efd3b99e81cdae491eb76dcebb04110e412f2e3fbd19f4e78e1a46a34f529c9f4e87c310fc4d2bfd7211bc99611b7363f6df981000f9616da00f843d6e4c5ca6f477c9ebeb3f504b03041400000008}
\pessHexLine{000000210073bc48e6479f000030f2010022000000494e54454745525f484541444c494e455f564552494649434154494f4e2e6a736f6eb4bd6b931b479625f87d7e05ad3eed9ad564fbfb31fb49a2a42a4d495d2c92d535b63b63347f92e84a26b29148899cb6fdef7b4e00483c321081cce4ce545312e1e137c2fd3ece71bf7efd3fffcbab577f58a7d5c7b6fec37f7bf5879f6fd6ed635bfd63b9ba5bbf4e}
\pessHexLine{77ed0f7fe4efd72dddf0d75ff0cf57ffc76f6d75b758debc3257da5e893fbe4aabcfcefcd7747b7bddfe6b4dabdf1737ca5c39fe52969f3f2fd6af5a7625f5ec55142de46abb8ada5ba56aa841986e43172aa75efef8ea6d83a8bbf67f6ec47e4eeb4fd78b4cc9d625216cb0b625e99bc822e229af5b0942a6260dfe2649e7e3f67d97255d7ff8bcacf7d7edee03dee27671ddea87be5a7efe70b7bc5f95863e}
\pessHexLine{cd58d34fadfcb355fcead5e6f7cdc3698d0ffe70bb5afed66ed2cdf0f87fe257bee3b2f2bffeb0b829abf6b9ddacd3f57f7bb56af777adbe5ae67f6f657df7eaf7c5fad32b8cdaa22ff0b7f8aaf26971f3f1d5e64d5e7d4a779fdaddab7453f15cbe5f5caf5fad3fb5c5ea55f9946e3ee281f52adddc2dd68bdfdaabda6edb4d8594bbe143217f230aafd67e5b2cefef3eacdaed72b5de7ee58741d6f035e2a1}
\pessHexLine{fd2062fbc51f6ed2e7768706ffcff02b7efff3e26ebd5c2d3028575b5df8a1dddcb59fd262f5e39756ee39105bd9a3add9f0d7b4986cf32be6f87ed5ea994e1fe9e0f0c3ffda7ec03fdbeaa65df33bafd3d70f7765793b8cffbf2f1737eb57cb555ddca4d5d75718a5dbe16f38ace99ab38c977855ae97947cf7c75798afebfbca69c094d625dee615a697f3f56aab0c14fbff0e3a90be2ca03809cdd7fbb1fa}
\pessHexLine{c39b1fdfbdbb3a7dd72b74f661bdfc807fa0217abc6d5fd67f7cf5fa3adddd0d43503e2d17a5fdf1d5dfee97eb2bccd24dfd5ffff366bcab8757fc905650bb0f8b9bc5faf99dd6efd8c9d5762cda87df578b75bb7b717fbf2feafad387cc362feeebae7da405dd7da88bbb613e5fdc23546479bf86b2a4baf9e0174f4a87cea2bff5fdea869ee5fa7a415ff8e26eebd75417056af35bbb463fcfec6f677c57a5}
\pessHexLine{add683b77941477f5d2d3ec298d07ab95ac12e9ed9d563f77105031cdcd373b56fd47f5c5d2f7ffff0fb72f5cf6fdee97fdc6718fe37eff66639e8e5733bfeebd6d5fd1581e513fab91a6cf0d933fe66b5f8dcdea69b7fde5df1ad5ede0b83dee2e6c3dda2fdf65c757ebf40305e7fb75aa5af7086b57d41a06bfff15c3d5ca5df5fe3efd7d067fc89aeee6e5b79ee772268b75fdbe7e5eaebd57a8998ffa1b4}
\pessHexLine{ebebbb17f9c1c77da65a612ae8f5f9ea77d8e9e7ad2a7ea8699d5e62cd3f6fe6e2ead310d9bfbe604e0e7b1bd0d9ed7279fdc2fe8e2dad2c6fd62bb8696056b86bd8cab32d846abdd148283722cc87ebf4fb37e86afb82dfd6bfac87ce3fbcb0ef77689556ff6084bfbbba4b9f6f0918ef3fb715b1d4b7e873fd09fafd69790d956c37cbcff067cfeff850d397dbd0f58dad7240946df561c03cdfc2cadbeaf3}
\pessHexLine{f09a7784ecc3bb7e835e2b8de0c316f97cab4fafb7e8ea9b7c34b013104aabef53863a7dabf7fbc6ae72885a039a409448e528805d80e6fee33eddacef41194006b66ff66cb0f33eddb6efef2bf8f90b23fc9f11d6af31f2efd6abfb02fcda808e41fb37ac786731dfacefbbcf601aff3ff5fd69fb371ff2302e2fec773bb88bcddf7e78e8fc36ad408e61a3772f7df1c173aeb64392c1e6cba76fd565f9d406}
\pessHexLine{1eff5248bdebf86d1b82e4d7ab0ec0f5865ca77d4965fd8d5eb7a4db5be08f6f32040f6ffa006bae177dfdd2efff9e0b268d18f8b62582c48d37a5837eb1e1edfac6d02eee3ebd84abec7a1cf0ce5505b2fd80a1fd269d11b67ff80da496def99b99c00397dcb81c30caf6ed7bfcb05e2d5eec65deef20c98ec0b42fb0aa977eff2f54cdab9be50a2e60f1bf4963be5daf0f60e716e6baef71f299079bb92be9}
\pessHexLine{e65b68e21b84b9c5cdc7ab5bfc13ddaeee6f5eec9537f0b8c2cc6b7b3e2538ed6fbb18fce89b2feee07ab9fce7fded371933906510f85d8f2ffec45d7f2dadaebf7ebbee6ee10bd3aa7dcb2fee0b20a521ba7cc34effd9bede7dbbaf1e7afbe693fc3d30f4b77bc7833ebfc19b5eed16cf012636a1f51b041568cfe233e2675bdf3fa52baebd0f0bfec7cbfdfbc5f75f96097ee6950acaa857f0118802c31ecd}
\pessHexLine{dd2b42ce57ded8d3e5fcffeb55f0dc90ba453bc4b657f5fef67ac19570eeb6207a7cbefb9f377f1984bdda087b758b57e42ececd56ccaec371715b3157fff366f338b716bedb6d3cbc86dce50dd7b68f7e86d7fe7ab7b8bb7a9d56abaf3fb4be288bf5788325b797d6eda1c3cb5a6da0ed656d5f6f5679f1516f3177973ec395b4d54f4409774f7ae4c2d63fbcf9fe7e717de1db0c00e6094d7f1a70d8650f3c}
\pessHexLine{2cad5cd67cb72af3b4d6afc11717152af9b4c77648f8b2a776c0e9b2d67fbf0156ffe768db511a75494b685abba4dd03e1bba4f1036e9b6afc97f675ea6762a3a9dfdfb4d5e7fb753aab060fab7b75717ff70f78e4a956efc80629f1a2866faed3cd6ca377ed7a63c177934d2f19d67fdb30809fd2e7c5f5d70b1a6e16f40e1b1e6cfb7ebf58ad3fd5f475e6e7efae3fe26fd69f3ecfb4fb7e7133d7e2912e8e}
\pessHexLine{347abd590d9e69f5e774ec22469afc7c73b76652c04cb3616f646e88dec2f86e4e156ca4ddbb92e69abc5fb4d55c1312a6336d76aee091573dd7e67bc6eebb4b5a6e9603669b2e065d4eabaf330d2707761fd6be2ba45cb3cdde9ef8bb8346c3cbbf6db76dbd9898a2fd7b7fb759fa9b6d376862fad8661bbe83a7bfa9c3f7ceb6e526f839d15bdb7d8837bf0c8bc517361e0b3713cddf6d97a8a69b3fecdc5c}
\pessHexLine{d86cd2c2cfee065dd8fecdf2fa2bb723cedac6e9036fef2fe97abbd17541cbcd2af4050d2f13fc8ee87ba6dd6e7774bad930f48bf5dd7cab01f1de2de6477d3f41cbd57c4b6637ccb71ac338e32ddfac961f815ee71bbe6bff71dfce3bf95d4be6e8cccfcaa6d969e07fdcee64e5f0c2c69b858acb1a4f79f7b195a3cb9afe9aeefe7961d3cba6ea6499e9c2c61b9a7c59e3cbbcdac982f674e39f6f6eefd7f3}
\pessHexLine{93fc0b1730697f7717b49b55ada1d5653ef797e5ef97389a1dcdb8c4e51eee465fdef242ff7cf8c87fe756ece5cdb79bed973df084be9f327ea7b4fa7ccb0970f7a8e525137d9a2a34d77a6391af97777323b66b7ac9301c6cafce347cc8219a6ef7b7cd26ebac456cdb5d365494fb7a933531df90463bdfea22ddc357bcdd6de15ddef212933c6cffc3b098bebafc811fb7e91eed298f6c52182f7fe2976119}
\pessHexLine{f3f2f697858cc327e64defb0f5859a72f0c4fb6d22c7139e58a5f21401ab59307a985833d772453c71892d0ec8f1a2869f96abf5857e7c684b277b41b3cbe662683a1f69372b29c30ed5250d57ad2fbe5cd0f042c3ddb49df356eff025170d38fe3b5d1ae9f7392433edf60997730d3f3730c64b5ef421197bb6d92679e6fc08fd9a56ff84599cb7e55fb9049f56d3bf7e3f241ffc72d6736f9b31fa4db718a0}
\pessHexLine{f384d29d36fbf9afd30d01c7e67bfbd7c47320d36d1ea2f2040adf369dd4f1a336f3afc616934ab679f789f9fbd7257f9c51e98dfd4ef1968316df01a62ffad7f9863fde20329e6716872dbf4c2c23bd59fcb65c4f2e341db49879b97dc3095d3c68f5231375e69b3d5ed21d6f3745f70e9abd398ff40f5a4df3a5a1e12f29b7ebb3028909275bc0092feafdf422e4aecd2441de369a1ca6a33633ab77476da7}
\pessHexLine{d476db709ae26e1bfdedfe3c557db7e0584f8ff8108b6670d4664b61da1801636a5bf67ef6e7fb1b6eb1d6c7537742a8477e7a880887bfed7dcde3df86fde7ef7efed377c326425b2fcad8af8f3de8e697dde6c39985ab4d235aecfabe366e3f9f4cd2a6c1cdc7ebf67ab12af78bf5cf373c28f958d2f78b9b3f7fcdab45fd3e410f6fea6c83517c71dcf28226ef5a5a954f63bfefc8e4861d8cb5600c1fe10e}
\pessHexLine{873f9f6cad1dfe840052879df6d906939f0102bbfbfdb1956f1a2d973ca9fa9a7f1c138aa39f3719408fbf64d8853fdd9cdcfcb2cb56e0b3f0b2af879c85d9666fe0b76f57cbd36870da769377b16e938d56ed61457daeddf2e66ed8e21bd3e0a3963fa4759a68f1b55c2fcac802e971b31fda5d592d6e29ed3d0faaf2f8e9f9d63b4239f96e1b5f39b62277d26ef105aee5117b3c6eb4c9e9b86c50366de705}
\pessHexLine{6fda5df0b97f5dc164c61cc5618b41b567c779fead761bbbe97ac2030ec6f1fd62fde3e7dceaa80f7bbd6c9d9928ed66bd7da977a9b7a966fcfd11a1dd361a0c01f2ded1739efd9df6bcddb33adfe6cb741f8fa0e7e1afe39b89872d0e34f3146f1d35db71dc333e68db6ce3738735afe926e75dde51b333de7bdb66e7c14709f8614378daad431a9ff9a1d1dbc5c74febd36dd0c3069b979915b6617ee73571}
\pessHexLine{df6a2c781cfc7c3e808c359a1d51b69e1e4fb6185652461aacda03543821910f0d868d34fccd848340ab1febc736fac363e879f2d3b4337b68f6f79b455fae3e8fb6789356ebc5d9e71f7e7dfde964bfed719377eb763bde6205ac46bb7accac1edaece66a4a97f6ad1e2f6e6d9b0ce7390ff7d347ed773329dfddaf979fd37a54d4a605bcd577708da330f1a0cdf730cb8f932dcef9ab6d83e597a9dfbebbbd}
\pessHexLine{1d0387bb1693dfb809dd677ffe01b87f7d77f6e78919db34d8c5ac9911a00b69abc917ddcdecd906ff6874466d641c36e8249d8961c3af6f5b3d6724dbdf27f56ab382b033f6ef470ce1518bf37afca8e99b4f5f87a83ddf723cb41e371b1de59326e34a71dc68c6884e1b336766b6d11d2672b6d98f37f5fdf2c711853f6976e100ffb4c82749a6638d96abdfd36a4ee44ff7d773933416088e5bfcbaf8729a}
\pessHexLine{7237d2eacdc3799bb9860f71fc8269a21d5e3a6e6cfb57e8db75bba0619b1bbab7eddf5bb940ea66b1e2d2771c5a8f59fd71332e7acf35592dce34396bed5b60779a8235dae03c1239687959a3fbc9d779777bd6436cd7815e2f173767246c16fd271afce31378f3b89e0d0e80b1701c0c3ffc3e8a2637bf1e30d2b312a6d74b46da4c0cea41e3cb5a9d818a9b261be4394eddf62ddeb5cf09e1acdc4db419c7}
\pessHexLine{9b9bd5e69ff09a8b91158bcdaf90df1723063b458f0f7ec39f93bff3e5ce9be649c3736331347bbc5db4ffed01be4f88da8cc2195ddbfefae36fe9fa7e7c7de14f6d09e7ba5a9489364cf7fd75f9f9f4a4c6e6b78d864d45f98726e316b9f979bf1832d3cfdcef9b9cb4f5620444fc5c5bba1e59033e3ca3339a6f7dd880d87b6c017868b35b57b988155fb008b369b24db13d6797db4600f08b733d70df622c}
\pessHexLine{386c7eddacfe6e96b647a768d36c6800103ef939a389f4c3efbf40c650dfe0fc970c079836dbf58390470d98e938b3def92b0d87a70dbe4cfc34ac6a3efe7dbb19bafc7276821f3642379c7fa6d996edbd5b5eff36a2719b61df2ce29ed7eac356135068d36cb7143b16358e5a9c7df35dab83a5d5893673af7d4854ef26da8cabddfef7336464dbe088b79c6bf5d375faf83e7d1c5f7dda34f973aae9f318f6}
\pessHexLine{ddfc3ca42a9f5b3fd835197cc4dcb06c4c65b3e97ef685b7663db61c7dd4e074f7ec518bcbde666efc36b639d7d7a6d5b95d9ec33697c97bb73eaf80ffcab5c9459951e55dab714abd693328c59fce4b7ac08b67cd6adb624a8fb74dc689ebb6c980aadeb67e7d86211c786a78a9b9c9d8b59b7caba1cdf832f1418b3951ff775b2da7defbe190ff03de78dc663351c36ee119df7ed8e4fcaf0fababe3f3b569}
\pessHexLine{f5fa7a717b3b161277bfef57f2cf35f9eb6d8305d7e9777dbb5caecffe787e8fe0a1c1a03313b6b26d873f267efd8ffb043f8c3739db629338f5e8e76141335d0f6b63e30b7703a73b3d0f76fccbe8343cfcfacb62ead777ac3934f2f332a7bcb8e62a4a19c94c1d1a6d535c8ff6be475f65df70e6e77f83762f57938d86ec1542f6312bd8353ad80f9f6c7376cdf1b011338cee460d7cd7eaf676b5fcb2f83c}
\pessHexLine{4923b66d878db099577bbdabefb93d1e7633b693fbd076401b8f937f461a9d03e6db563fae56cbf33f7ed924fbcc7cde960e6d77863e8fd9f6b6e55928b0fd7d1b0da7dee9e100f36ebc661af275263bdc78da0b5e7ed3f06f3fbd9f6ef0eed3c9d1dea3261bc73085858f5b6e6771a6d566dc661acd68c25cdc3f69361ef8b78d36396cb38a330084338e7ed764a8083269f81333f276b93942cd8492f3a936}
\pessHexLine{278d675f7b98e11973de8ccf5c23c2b05fc7e3f6b6c916189fe13a5cebda6dd64f2d89b0dd3f163775f9fbe84fad6e48fef94dc4b7c3c86cb24daedb9791df7f1fdce6f917f8fdf527cc6359b7d5549b3d3c188d07c74d263a7ac043136d364633dbe03c9a4093ad354cfc740655ed1b9cd1ff7d8329ccb46f35f11d133f51697e59fe3e9e38b2fdfd4c16dbc37eeac8218c4d834d09c1f3d074e39008866ec6}
\pessHexLine{b8f706b69f01d17379013bcc3fd4f23df3ebf8acee57ba986f3ab6ddf26ef1f1a6d5ef17eb7d3ed56836c9a6dd5fdaa4696e1a4d3c3ff9306c75d450de0d45e4263251e07a88f4d65f3774f9dc28ef5afdb000185a8f2c4d3fb438b76efcd0e06c7ed2438b37ad5d4f3738b3fafcd0e06117f6b1360d6b64c3588e2e551cff7c9e19ecdb9d999287065b073edb802ef57edd66db5df04e67b60f368555a6d7d6}
\pessHexLine{f76d36a56a46f6dbf64dce7dfb7116ce19bf71dce8b2aece8de571ab77efbe3b6d81ee97fdeabc1d6c7e1fdfc1ddfcb65d7b3afc71c700ae3f5eed8b2d6dd34687ece3318631fed0d0b2553cbce642097a4977c79ef2d2e7be89f4d7bb0ad6f83bd0100486fab25eb64bb52feb64582a7946173f2c56ebaf572344f649cf8f66845dd803f7f3df5c23ca9cf28ae73c7ff5a7d384dc0b7be19fef6edb73d4ea6f}
\pessHexLine{bc8f80cb068f52942eece06de302d523fc7ef1d3233eefc267dffd9e6e9ff1d83f16abf69229a34bba1a769fd0fc7f2c572fe8e241ff9ff92527ddbce46586bd8047ccf6295d3c18e3bfdfdf9467aac3784757af5911e9fa3a7ddb5e4722d3d33be402eefb76f7ec51fbeb4dfb6603f7d0d7e3123ccfeae6d7fbebf5e2f9def5b8b39758fa714fefeef3e6039fddd50b0ce5e9f33db24430fe00a5fc8a47aeaf}
\pessHexLine{4637d32f7ee8eabbfaefa755279efcf053e66bac9b33e5ede63a182119e71fb9bb3a970430f3ccd6610e4ce01bf5317aeee6295d0cbb22ebe5eab9cf8fa5803ee9f9cb43e27807039278db3e2eeed6edd95f319adc34d5c153876d10f3d487de2db8c6337c20cc7a7dba6734f9e845a17ddff639aa343c373083273df1e451e0434f55b3e1a127aac65fda25aefda9c8f5b8fde54ef2e439f2b727bfdd13c6fa}
\pessHexLine{e4c12798e5c9934f30a593274fd7aa8e1e5a0d4380f12b659b567ff5e36f53ef37f2c05f16374f12b08b456f96134064e4b9779f4ed276471fd8978f1e62d013da3f4e6ebee88161dd2f9d267bcd3cfa6fe9fafe82f61b7f3aaf6fbb077e68b7eb4f9b197c54b26fea812fb7f37dd303ccac771c35bd6cf887a6bbeffbd7939ca2f34fcc1bd27873928fe5cda4cb3bf7e025c0e2ccb33f2cd2c7e5cdd3655e02}
\pessHexLine{bb8e1efdfbcd627db26c36db78d6778e3ef4dc57bb1a59e31f7d68430aae4696122f687e357a86f5490f5e3c2c673b38532ee0699d5cac3a677bb8d8799cf4f0b65d13843c630c1f8a4d5ffe605e5c3cd097bbdb5fd3ea51158bf18617b9aaadbb7f52e3cbfdd42ca0da351c76a12f74c49bb6fbbcb30b1f7873c9e8be6f37771768d5a6d985efbb6dfc7a7747eda50ffcdad6a99ee4888eb6df7aa139163fde}
\pessHexLine{fc629730fed826d83ef7e179067fa683cd56c3f39ebafa7551eb059868ea61982138d69767f6f1b80cd5931f7ed90bbcbbeffd850fbfec051e9dfeb9e4d927a19593677f69a93ff599592279eeb98bfde3b9072f8f90677b985b0498ede0d75456cb273f7fc95ecbfca3578ff76d9fdac3b327e12dccebe6854f3edfb18dd5dd1e7d8e7b442305f70fdafe7c7336183c10e9bbab5fbffbfbd5e6f83f06ed4f8b}
\pessHexLine{7ad3bec2487fba5edc3eefd9215970b5b83b3bff173f7f355e4ce3595d4d6d5b5edecbdcac5ed0d3f59466cd3c3fb96732f3ecae5662ef77ed995d0c65eb9eaf182f1cbca90df84b1e7d91526f7a7881126d3a78d6e8fff9edbb8744889f7903c8331468e863a85ef13c253a787e7a4bf2820e9eab07ece2d1e1bea73c77f5b87ec7931e9f8b28f33dbcf8d3af4eabcf3ce9619e2778f6f43fdb796d1e7e94d3}
\pessHexLine{f312559eeaee6583bceff845df3bec024f6f4b4f3dfef0312f5139569c7ec9f3bbcdec173c3a2095973cff1c8f7bd4c14b94e16d2bf7ab15c1d8a313cb4fe9e16ed8ca792e9439eee6b9e3b1efe1251ab1efe5996ee8d139b30b9f3b5f59ed820edebfffcbb3e2c6f0dcf839a80b9f7ece6cf1b967f9e8e1c125d8ea7753fc78ea695e97d1af8f8f673cf15132b0fabc777fc993cfb3713efbee3eaf7922e479}
\pessHexLine{23f6f79bf23871fac267ff0797044fcbcd3de1d977ebf4f1d24f1eb2a436d7bfb28bef4ab9ff0c36b06e0fcc64b78134f4facd3a5d4d24ca3cb9b74d347d737ff7a92e7fbff946bdee16a8bfd5406e2a6d7cc341dc9ce17a8a4798eff25bbe1efb7a6a50b9acd70ba6e46f3fbdbf1a3b3934dffa294e83cffd9ad69fdae73491ab70fe01a6e7bd6d8fca265cf6ec900cf453e2e9e40b254f2e9d8db6dda5b44d}
\pessHexLine{aee88e3f39520ee2d2675e2ef5ea058f3e71feb74f3f43e01305cd650b9d347f7c0476aeed76057e7a7978fcc9674cd8f6c95fda503ffe39429f21ed5f974ce97ac6839b3bbb9ef1dc7326ed805f3cf1b12729d4c3534f30d4e3672ec6a3238f3e6330dfa7c5f5b4a2fc7dbdb81eaadb3ff0ec99b4f4e1817d9ed22c95d8b47f7cccf8b4c94f60d867f1f2418badcd4de5e59d697df5b82cee050f9d5e5272f6}
\pessHexLine{9199b874d8783893329b1f333c01cfb7dbe7bb6ca8f9c050156f6a5b70a4e56e55fb00423ce3e12169fe593d0c2be25713cbcae71f9a48601c1eda5e7cb23f47f787fff2ead5fffa23fef8c3dda7a4acfbc37f7bf59ff82ffcf7ee8af27f1958ee0f8de7b4d7572cf781367f70d119df8d555137936589b64a2d4b9145f8a44b97a69516533155c7645c4ecdf6944c74cec95695fcc31f4fa43cba7e95a7761f}
\pessHexLine{c409d70a1e7432aba6a448ce582372aeaa94a4753512027a33a53b2b62ca026db3ee3a4bd15cae45cf891b36c076c28c285e896882a92259178df3298724a4ce29f9242afe61a4b3b5c99c8df0a135976273ddb854a45273c21e2ade3d48ecdaca146269c1198d0f8a12226d973d389d7552a97a1f8b8bda76ed92c5a01a1d84b03506559a0e7312df7f5ab5bb4fcbebfa203175e782b0a9492163ccc95a9bab}
\pessHexLine{a8bd74114acbbde99a30de4a356373c7101a639c4bc1f70289369e93f817e0ec9d0cd5bdb05eeada9ad7d2db6453eeb69b9e03a6cdb7983dba733ec4ec52ca0dc3d96592a27a1d94ac67278db5091f8440d74a2e41b52eba28ca3648f5422b6f857651a658a01ea1b920abd3787d6b628cdee0654af6adf673420e9cd283acac9c34ba659531d5169a88d12fa6a9e44bb24d62329471cd7a7c5a134e159b8bd7}
\pessHexLine{4235895174dd9efd205618bcbfe33afa83285ba0c350c418d045f43d1aa57a69291411a517c9a462750ed2c68cf948a204bc5ceb5d17614c71ee9ca8814972008fa4b59c204215e8596f9cde505294151fd7317659696dadac357aa845d03dc08085efd2754c276c5c4e4a038ddb0fa1b030dd56e00be01894abc6e4ea0b3fad382b6175123ddbe044303179514372b6944aaf12bdb46552d24332dddd83bc0a}
\pessHexLine{b7249c8d3e85ea14fe4da41244b4b6341fb4822587e88bd34a9a186ad278bb907c902d94de63b367e53db2611f5480b390304738874001be562330504698a2342c3a5838ad52b3c058daa2bdd70a3e4ac7904c3d27e9df16778b7cbdbd8ce0415a8cca6b8c8f8066c490614ea9c05ae1f97cd42906697a842bc2ab8800a7099fd54d4bddaa1c7c81c1cc48db944fdceb47b325292572e8d2c23c25f5a3c5da9d}
\pessHexLine{eaf01c56604ead1622f78adfe1aea8279e5fe9ad879f7a90765f79a3d3916f7a10225bc3d3d187ec55c8ad2b4c47b4ad6192a44a4dc027c023bbc0d18aa953be494ec3711a25310c3b21fb9bb3fee57b00b94f35ed87ad88925d409c10d566e34395987763b411129e3744d1e86d5b7416e39872ce2ae06395d2b16678b03821637f02ec2146767871cc86aa1a7a5de0087a8463f5129e1cee2d08a8087cbe47}
\pessHexLine{3304522f4286a5c305ca0c436b5e4c08030eda4f0ec2217c1f46013e834695e1703107a61a0fe72a4a8fda69b8e06ce1fe9ab44a28b85bd17b3070fc7e4acc711496d18a0efdb1215b136a17cae822e1f8f849b2e3cb7a447854be795774ec59c039ca6c33e27082dc0949c3f56f6d1f9f72d22637582bd0055c4e6d98205f3aac3235657aea5e26559484d86e43545ad011876a9cc1409b36218a55e2f6e1a3}
\pessHexLine{29ad1ce6deb8d0626ccd24d3e080104b60fd22f85ce0cfa18e0829a5405f4af4d114409e0ac1664ae97e1e0e4a97bd8263aa5bf75562b6bd011e8a2ec908a354b165c4c0aa110185f690238df2d56a1819a2196c20c035a5297d18cadf1d78bd26ac0eda17fa35b8981463c13c48618029a4284525d37b29bac98ed989a55778792b30591deec44e487adbd62c2173101535dc1e7c9a0446c2346bd3a2d71a80}
\pessHexLine{30a8087fd465b0bd2683f8db44ac9835a80226ad705011614a9e10c62bbcf70e16be245615657402e3827f09407729480fdf1795314964b823f8249f0de26fcf40a2a2758024049c2627e4bc5fb4d55ef5248010fc3fe25fb40eeae60d4609de34e00dbaeb70afde4b6030f872a943eab94829b5a9014011063525871710effd0310848fa21760b0662b805515dac0b123f05b0476042d2d2dac28c335e9deab}
\pessHexLine{015a8236e24dbaf5a31f04d25a5698a1a1c6eb3ee8960e5706dbcc1608d227289576001639c2f5e0ef4b96880b1251d063dc4c06908041b78838195510664ed0a6ced33e3675039b6f440e057e0c6ea601b520206911605b9c1c994110808a10973286b677a58bd60a3355659d13b729aeb497670c069244049ec71704090185078609184104d8008f255c0d1960035eb0a76a6bd58030b03bf84a27a6e43d94}
\pessHexLine{57d94b8302880ee75713942a7b8db04e70015b82ca640dd8091bb00097a1d864606b40d301ea89c9854db8096927569cad8362c4562b0206d05eeaf0d61a21188a0370d49580cf4570943266f49d830390d6c582a8b4ea641c9534ec3ce2933615160f22bc061a4e41b8e2bd8b0dbea87a6b11c65b810e1ab0008320d8551240d934db0854e68c042f028c6a93b25888edc05d48f0460bb5028902f8cb1abc22}
\pessHexLine{2a0424c0c01e6d063cafc9ab06470800a0341801cca1254d8493c6c66f5beefcb66dee52da939c84b74f024c2743a79bb21286106b4d203cf81c010d241ca3ca270958043f8bb18c09402a44a0f931510f0ab1cd92dc73383823d740770028ab8217ca3160d6c0786103b06e402304652d888d7a6f11f151224cf720423452d54961bbdb51f7dcaa94084c526a44a0b75064181246088a08a620f0ab424483a7}
\pessHexLine{cdd1e09580010b14c354902f90b9deeca4b477ad2c6f36976fecbdaf866d46dd1b626f06ecc2b44b6b3a0c4f06305fcc1a205387fb8a8241c068806ee04c8b86f0d7524e0ae4b2c5dde1da0274ba08c40ee380f923c8027c1602895418c5e0000fa12cb1c34f57805b8f28ea41d9017d84714a8f88da95e2df5528df9e8f79f058218335490478b09f06b82189900ca4629e00606bc0dfc161552078f867036c}
\pessHexLine{00e0ed53c25828fccd051277b50cf716d7010a81f702223ba8a885b324b6b1125e2240f105ac00730b2c501168008a25006b4564450c8019960b64ee0a5eee7534c2e7c26f7887909c0d800f1087e3228e48157f87f8a9bd6b8022c5a82880ed80f5008280fe4d07e83b2f7330c19fd2621f46a191822c1f06e18cf1c20a1760f4113c7808ad1a785f7a443dc4d8844f54c0dcda0f530fd9ae5f20eb049e36ed}
\pessHexLine{3a3c6111191f0154184055a01bba38006bcc5e842f00f8ad564a0fdb80c1349f417d3111ceb9d22e90f850656c8f896b20d6f60e3401a40cca8a0904c7c09b58c6190f13b55dc371c9c641d0a0b7e04d88b800ebf6a2cf7cb3bcfe7ab3fc7c081d0c66a4c14e40ebb4cb303a1b343e0f08a5c1ce4ba28eb884e1846c01d81ae07924340ca42cc058e50552dfdeef3fd248e002810000cd04d7e46a0678258632}
\pessHexLine{c1dbc5d4c0c8007fb401758e06831deab0ee01b952695be63e72a8937f00fe3b7cb5f1a6677c1a9cbf02e7c0c035279ce482480fdd213881295a8cb1c450eb164dadb6418545706546dce602953d2c47cfe042a10029d49e4871210df3034eeba04cae15df805541ed0d661b7280a58c65b0855b35731f77388e2410e0c7d00a38d0e25d561a4114b8db4339b24d15215cca648068339c5a83320743f281a1ee}
\pessHexLine{49ab1951efdafafe762f4c05189cd734abc2e9001b374023416542e854bbb62070c9a40cd26601ae61acd00dd7c18400222684ad58acf4fee660150ea0ca217e83db68b82af8feac015b00f6606006de134a105a6b161fd801c122220988502c08591aef745ed660e78bf501b7299e341d06ed2a505fb09ab30e6a059f9985f0c220f846b02758206611312a01bfc0a1433b0534735ad4c141d43d8c8092e540}
\pessHexLine{322f0060115ae10f5bf23566e04a031004c807220a9f19480d019ee1ea80a26c310583aca7256e5cca72ef38e19352928471f01708f2113c0d94067f9315fe9981960241a04018ccba41a7121405df0cf584736fd3e27821ca832874a300c2f0b84d1101d71504d5ae8541d82e7098a40dce83eac09b60d8c11a1adc9b22c45111507b5ad4ee66f4bdaf94d5643805af148c0ec801045ae40afa631007410631}
\pessHexLine{c0e06bb637072535c169304581bf839602cfce88dba690ef9750410f2502570e889b20741614d8800c3a9d41d5c4e00fd13f3e14622ce8bf6443b817d85bad71465176276af65a8261b4cec013e7486322234ea0a7160001df2262b2f01e1089c905e48c1950b4e3b392721865eb26c42d6e16eb233f02fb922570c111a0c8660906d20c02381089ab603e9850288a3270fe6042f0d6268118433f9c83434e6d}
\pessHexLine{4ed6d1e2702960512a59c19568b84560580f2f8c4f700a814516b03bc93d1f877897d05638af600a5ac48c0034e11f1f367b587ff580f814d0a51cb4e26a010257905a424d8007417a6084400d19e3077746a2034aa7118a44c28759d54a6ee50289f7bcaded107236d86d4240852cc595995cc1bb2aa8093e50c40e738c5c2294cebbc103c1ff546e4449038013e6251e3372224bdd3a02720e00053070b879}
\pessHexLine{0c16180ec8834960e5708bd0218c3350bc291a9f0acf0d5251e0e0fcbc3caef1efbf2f1551a220d4920943a811bac08284ed11b0252366ca823770400d1508cd1968510033e14e576eaaab7979bfa6bb7feee529076d8f008f0ac348a680098ae849fb002f8348ea412b0be09a47ec86d4a405be5c673c00131c5dcb3d91f7c8b940078094232275afae900cb9ec940d900dcd8700049e08f68749cb60a00889}
\pessHexLine{005160ebbef602967181c8ed35a97b07a3b92c1db503eac926b95880ada02c3e448599c22c5a7e5b01c58576623474c01474045ca8b7a917180629d8e1da83041e10129101880f5cb5ca6804b0b4d508ac600ac9e3bf7254a2675b608615ffd261a3ae416b60a1715ee2239a9260855ac33a2ce06cee051ed4c085a99c6a03d583c7331da34d942f5d101d0c38da061cea00a8e010e6456e8bf7ef7527694d51}
\pessHexLine{bd16a1abe3440266658033aec0c300198ce1cfc0e0e100412d8b4fe0bc70aa9a015a9c97f8f3cdedfdf1c617a83346298217806fa944c7028f09f0e03dd8398cc4c31a1ad89913c580a70909954278264e541890f3b27e49ab8f8d40696f14b2c363075f8917208bf06bd860301133095b53b97ab8670d5d01c2c8c1c1e115606078f08a3ffd8cb0c3001123863f47d0b7eee14d11c07d86a903bdc7ae0a7404}
\pessHexLine{f15ec818b8b9dbf0bb2717f2984abc14e2859b11f588582202950e1e89405af16db223b663488121001422f714012d3cbe3f5b58a66de06115941b410bcc3bf509e3fb65f9fb095ecf86db513e17802b4c0bcccd4339f151f842613d9028e24e3202f415fa019e0b02ef9202eb82cbcd7922f8ed2ee038e19541360b434b409cb0dfe48a847ff188dbb063a508665573a0b024cb40c130519db80d68e1c66b9f}
\pessHexLine{5a1dd8093c22ce2968ed10d210aeb96b038c1424c17f4184ebaa77b8135f4405000c0db118a00dc01388237502ef29b77228ee3193857f268291518153fa6c3c702ed7d9997b6165038607420394c6578b8a3900390368cc4961e28108ea6572fffb50a1e1c18542ed80cf31b22671f719e40110d7ea0c1e818f7618f08cd8a7c240a2492f41a5e145b5008a6c3a5d26737337ebde1035bc09be911ca5184008}
\pessHexLine{58974b465a6017805ef0495285e6c04f807e9baf8dbbb484f34a86522ed1a0e3af1cac3ea912015600d700b041ce7dc63703b285ca1c0b63c0db619adcd7c47f9b42be09d57698143b2fefc44440311161037ac8a67844de8aa818c0345b6a12e6286b033d8ac086a04be07c604d1261de3452c310ddbc409eabd85ba497369708c4020b0160cafc7f920b9c70d2d20161bb0c4c256c80f7810e5b707b38d750}
\pessHexLine{22060360605edcd14690043c092d85ccd57b99a2225f058227bdc5ff022c01bc1a1e5cc0c902f8572d4d83b402fdea93cb037b7127fe0d58334a589e3001838470686115504887a9d4c678fc377404d8107600b29ee0d68db60893ae2790ed0991bb5be079d6e5d3e1a046cb3ee84464639291502a48442aa827fc828e22f58ab18cc633934128a073c07d5130340d00c14e89dc40275eafb0378a90faa07cc0}
\pessHexLine{0f00311d3d03df338f46f70257570d38ad026cadc9796eb11827b401b7d1180a80193d2fef5449e14a63d2267891a31eb2b54208f09b12ba5a992ee68b62021922246256750decb33840f56888bbcf0bdc24dc1e4b1b56736caee008008585d8de16574de76a78b44cdae0f201b45f496001e340e23da83686d573677942da704975ba3980bfe07a1130b709c4748df9f10ebd23f8260d220a3b7398ad9802b8}
\pessHexLine{616bda34a062a0ed0c380cdc41d6735ed8eec684c3589fe8563a98180291009b8462804ccb5ac12f5cb08613284b173073058fa2800f63edcc992b1ae33d2bec913570a1a1220414b08a64b493d03cc9d547576028a447f4e34c3a010385cd717f8fdbdb15a014da322191c3b8abe4f7e0adb982eb0104b3865ccc7e419897e09bd561a284a8807e0e930677a0c906e1c911aa8c4e1ea0304d2df8501a21dafe}
\pessHexLine{c3d00f375a994706cd60f6842988763601a62124820dba2ca0a1dcb7ac5639fc1777f6402e00d96c9a16751a86b857035577d07c60495fb83b090fa231a160d6e016e0d18a9e07ec0d4e00111ede549366803f99a9a563a8c7433ef7810594d27acf2492a05f202f01ac01d6dc2c628c94cc4cf1aae347f0440103e99d8c02480411c47b7d99b813ec142d386d92b039e6700863f016399a6abd53dc478a06f0}
\pessHexLine{411ac10d4d8fa985372ddcfbe182a5b53a5c26949760d5030a810ff3b2345b63825501a10036f56eac4648ed30b38400d824a23ea0773180da190403ce5d8148705fe732a93fdef07e221e30da030bc7fd35edb834499c68a0aa1674086c1b2c2a379bb8ff1880b382c6f74995101301cba1aa40a7f652b99b6b890e3603016400dd3c600d9005f085822976045d80251015c72bcba032c087cad4062f2831af}
\pessHexLine{39c8004372e6c241de5c4f7eb00f0e2d55b596d01c2005460faed99a140c6869aa1a3f71b5174603ff078cae30bb05810354cb01225fa8bd8fd710810a75654e4137c0638e4bdb9d9bfc82098359216825000e0964d5356215372a00e58cca0c1cb25e26f608de0012c7caaddd0c2001640fbf2a8507062f5c2c29e0d5be060308023b1518966c44e74e0f665c829096cb443ef2b28a8983ca48b027f244e27b}
\pessHexLine{d788bd2d3855f7dcba832d611a114e628503d2882fde704d5d76ddc46562dfb7d5e7a3016e2d78c07db8990837e8b95d90bb033e068f23bee2522a184a600a34fe70b06d9f40464a052f36e2421d1e2ea8dad300352c85e6ae60b709ec3e15c08d6073661c261a8199800293730507bd2b000ac09960fb60fd97cb3cda42d322c1f01016a144958b411db45e0cfb0989e3eae16a235e874b533909421005946c}
\pessHexLine{450192cd13ac0e60f53aad4e52280d7080056d0384013c05a073814b8770c7d1021900d64929abcc31678f7fc0e3229ed91840420c62809b12b7e2fae909deb170812d72b102aa095e9324d7038485f09c62c53794a098ff0daad114660fa602b005e4a3b88a36a13dc32ed38934f0e01610b098f725244023fc60f7ccfdcf09610b1e1e2e4f408b99970f5922d9569dce0c04c54c05ce779f96abf563b25a42}
\pessHexLine{e9cdc08982aac2080d631909ba03fa2df86f4412501c453a02bc0e6e0ec20c15ce226b40d954670492bfede94d285219e626e1ff6c680054dc650593291ef118e40a812373a93f00abe0e37c251e724c9d11d0dd19598f175300a932bc6b46508c0e9aa9053c394217d49ff834d9447c5e3b5511a02182fac07030def8ffc5ab1979470b60bd64d03574894f49a6a7c86c1cab64f644bd16b0a392e1e3d3c17a}
\pessHexLine{bcc0c4817844bc45652ae414cbd8e47e0fb7651e64bc19f095021a88b058a17edc92f480e5926bfccd7862e48ab1cb203850d4081cc02577b0fd98fa1494db48dbd430dce75be29595011d02c636f8164b017821c22a0044c33d5541e6a103f00d421673f7999f089a1ca600cf20ed31c24a20bc4a293008895104e3d702f009245b56b8361dc1f161789ad895b948c0415d79009e00d912ede7041e807e6ee4}
\pessHexLine{dbaab9291214d07da5c3525e422d0a4242661a09e0851312c4b446a68c60d481b66cc794c7a96f838a9c5837d4b015aab70cf8b70aef0c56a19824d91bc061354c5505b68125ead43cdc26c245d096d934f6e020c788b0cd35d28f190602365405930f8aad00d0a0269d5a08ffa9983e855007df261262af8e120e4b562e2515e6c9c632c10ddfa7dbd3c345012154a902f2cb8314dc2fe79a16d743536b7095}
\pessHexLine{f0d316830630058226798260588952022024c15427840d88ffbbd5ea20053d1a07bc904133303ca2629a40b3bdab3c24c29dbbd625b96302af26a6c347827e43651b26133cab4f49fbdc96f7a793976b85e63b2e9586ea00293c0f8d0484d6ce752d03d32a121a0a929615c8780ddc54eba272b9018cf8bcbc4dfd9476930ea81a7c93a255558b2fcab05c991acf3e14d9a38a3ccc212540b2460bb200922790}
\pessHexLine{6c80458405552665ddad5fa7e3740a002ce0591896122e0109a80087988310b278d07ae645822c69da09980f8ca3f860e8491a0ff2b8b1ed905fd3ea9fbc3efd00fe3131093e309396f02042e2a11ea0102011eef600c1c3770d7b85dc5893b9955c8017239c8071da8f39addd19c1076a566dc66c83ae442058685ab3860bea350407dfe81a3cb467be10706eacb604e21166e465505e37fe211b119b3b307f}
\pessHexLine{39e0b8aa1860d64cf78b7908556a808d208625f9e8616bae574bcc1c6c8bc00b5a345799c90deda88069e765713d699fc5004a8c5eabd5cd08cd2359b96312c00332743a93cdd7168d418c6bb0a9928011aa8196422532bef9bc98ed09f87d3e2937ba80ef7530053314e5805179922c77e100440a7808807304118b8e8b095c75d5ae241e609c10f4b06e75b4b5c95427cd0563be2f5924889634409380cade}
\pessHexLine{2a9199f35b9c649e3f143442d3b380fee3c310a9e3843a9c842f00531e5e2bc0121ec1b7c5587286cf4d69c8b7044607d3540438b159c47f983280478cda30114b8c7dd866e88eb43b34cf8385050a0dda88d8444215108d1c534a144f200225d25d38302bfc597a2d11a644b79f460fa9fceb92121ef974ae00615632d33b1266a11bb80bb8d188c088402222d0b74c1e10ce499aac4728c3f783aec3ebbad1}
\pessHexLine{05c60dbc38de5af78cb8f06f50df6ea38712aadc12c645980c9f606b73606a1a2e400ddb981d4883fbc41ace896b59d362befb7c7bbde87bef1ae8ba4def09049e272b003f4d665a95899c744fca9d614b888c08f470f9c2a38102a06f3ee43af351bb73ba07904601de2a043c804cc7dd34573b8fe799e804182242bfebd0c1dcb8f50bfbd5dc09f340405d016ce519715f8e72c2b9bae68acf9da97896e70f}
\pessHexLine{23b781a3e5461413aa2453e5b869d221b8020e4bc47ed141252c18dd986a0ca7944f52cf25d02ccf643a1dbab61eac471504c5000d61962fcfa7769ef2d40085a062e0ba0a318a49c000c65eb76931a71366c1e0431cc88f65ca852f1850974b82efad4e225c681ec80b12eae2edb0eb6d1de93e978b822fd3d28e5c202052d706a0306b07f0d579161ab8bad51224fd393e0a5e3e79e670753aae5cb9bd50a0}
\pessHexLine{f99846efa745fdf8259583dcd7cc33b3807b5ccb83971976578ab381b9f6164a6013be1c0454f0b4160f0904ba0d78309ebad0715ad6c9e143f80c07645b23e85d651280d60ed809f1302680c3e88c2cf0be15744573ff9a5c28a50c384f54301a420e841d67ae00ef79388c020c083fe140e840b83a7d6a652844a86f4256ee00f9027b86974de47f504ddf7393795ad69bc38d576f87a3e315a6da84232482}
\pessHexLine{17cd1852dd033454f19407c08c138ea9a8f0cc3c4b989c1ef270dd6892cc81a8d3340740f7da6be071a550c1574b95154ed516844bc445384a6312b413f0a3348c1a3c21eccb76077202b1671571b80eeb205d12e4b583881acf7d55e6511505bb861717885ab978cffdeb282ba6546dbc0b78bb8c15b020016d8c89e186c789185299d85ceb2d218607014f8a48828e819c65e551008f38cd23317424b91880}
\pessHexLine{76371c5945cc6fa30b00db5a05a7878bc09518666138f03600b7aea78acf2a05a856c241e1dd3374821aef99242222bebd6b2778565fda0941273961dcfb05f7641272aea927aa47e46279b2996bb8165caeaa4806de1d4fe3a8c083ca205a8ee77dcb794927e6941a33f2e1d1a26b40c3808d8239148e2b4684d32e16860bc775a70e0545b4477c059e3509bed8f939418f0e8f407d28c767f0001851031f44}
\pessHexLine{a06f3e155b7df73ce1a330a1f0ea818e5c4993c9744c4663669ecf093c0ec88a3b85cc5192f844c072440a9034703bc0b10ca7006f6182cd600d817e1ea41952615ab274cf732de7a59d266405b84080742332776085c0d77552002f12982f5c6a95c0be095cdc1bd198f95ae1f023e24ceaf830775ed2dfee0f73a2802531588a4cc670b95404c5b208707a4d2595c0242d4fe8c708f203000095a0cef20d10}
\pessHexLine{c600f247e4bc5bd03b3cf211b01881b16ab60b3b1487c82c9f606138b258079f0714ca4d70098b132664d89e0125afa964a6aa8c09e24ac2e3e4398c11ac483947b513a63395cc0bb045260e092578a85604dd113642d659113983288732ec86e973821e81c0c013d10e83047d07bdf1e0a540e87a938b601b18f7009c72e0b136f2f90a3f85681d0c46b18f9efe7abf4ab52d7bdf8778a66c507ba00616efc9}
\pessHexLine{521df074ca46668a83e8176e1124eb8cf209311dceb5768d70c145a1367a12ebfdeafe861765d713b7071283e1715c120764f510e3807d522fc6038a05db4dab8a59e00276a378f812eeae93fe97ce73533b51e7cec4371e4ce2f11f8c55891000a653bd405c4394a8c0b13cbe0c08d611fb9925647c02da8b5c80a4677227fd3fb0e883f3cf8875c21a9ed32d09b3a958efc4304f19589c8971c098a15b07eb}
\pessHexLine{f5cc50cb997be550030397bedf3afa4b5bddb4ebb743e199d7d7cbbba3ca0831561e9a8677cb563a8c16d3219500a3d12d33a10a3449d4d201b84264d403fc826bb712bed7ed53081f6eaeff979163993d931e416b0d5c868af06e007218a986cfb0ac36d1ab03b1ec3c760c42832894b9840c24119839d61f0bf96991dbea60b756c339e2132c082c18be40d7ce03a4425dad2c06fe2d0889df9b653d07ad31}
\pessHexLine{e73c030a2f07ed4ba23c16b09d943de1335933138889c62df098690218c1dca0670f506fb9c400ab0372b4987de64214eeb58321491ffb0310bebfbd5baf5afafc2f14f52fdffdfca77db9a4c38a3362f0f70ea020f7008c9605e7057eca5760551e8204a968f02708aa20ec4a792d7b86ab834bcb67659db0f36a4a10c507592a308b8dc133c17fe077dc35aff0f6f09188e52254fa1ce839cc07ff04230083}
\pessHexLine{8967e4ec6a2d8c1dd7e8501a89f0c263e1097097a73c6350ba88c82f012af5dc9b45f83381c0cd34118cadc08e32a7b44fd73b11491eb1beafed97653a0a3a506a3065cb1a3af0a0886502c1c018a673021a67a6b1a9c01d7553a5561958b8645b98e2aea0e0fb0a0227e278efeaf6f68e5d71c1fd9e3a4b583466df090d23c557960e51dce0815fc8c03b68902495106e30264428563a6940fb32e83a2ef1fb}
\pessHexLine{c5cd9fbfe6d5a27e9f80836eeaa13b35b0764b95861705e6cd98a05ea514b52a720b26e31bc983f88eeb494c2045a817a423ba84cbc43d5e4d97dc4316cc0807390f2c7003e2cc641a305947708c196e2c930426c7323881b431b41e75b7c2753923f7b140c3730d3195aaf0bfa460e24043c13905d701a800e705ae04b15d82ed26f8fa8889d4052684518dadcf087cd7d2aa7c3a5c5487b681d442d3095b3d}
\pessHexLine{c821cf2f495025c3d5f6267df208e5c082f059a00542450463fa042e339c95b64b62db2445ecf5d4f3bc1a007f33b066401e83afb1b10b505116bb013f0be0ee0828505b20e61c87dcb2ecb88820f6ebc08fe47119f8340123e7362c3437fc5f08881a22b2e640029c0489c7f01912365f0162404f00076543f80508ce52f7d4dba4b0c31a5321823103c6054c58e0711e5334218589cc1915705ac000e0523e}
\pessHexLine{36e014a60233f15222ec3377498649416f308a2c277b607a0a0ac2855038e104d799e1d999bee302d3dd11fc417b191e0d8ff05aa6ea9450ad4614259adec7e369718f55339025c2c903ed034670e31484802555b87eaf3ab8afd406fc14c00c5e936710921976d9a0bd1e31eeac5c84d09db413a205c57432c269005492cd013be38b606f4c13870a56a7404959cbc48a4822c94d1a90a32eb93db44fcd3d11}
\pessHexLine{b95c52c06bfe71904c025f02d0c604321077204a5f100f40ba88096daf3c0cc4e235327884761a07d09de5d1c6dc98c014a68521482c8e4e18586ef7c125b6c102314c05814f2b0fe3807ec6dc2b7e802f438440c8ca5236b00acd33cbdeb97826280d75f28e0ac909f050d6b800114964aa4a712b04ec182054833c16cd2007889b156bfe88542318823719c2a0ad67ace0a1e2e470855059bffeb45c1ce452}
\pessHexLine{0810a9cac5da6e87c860e1afb84a6924c82abf1c9d0b5bbba43900d0c3ad07d87a6b3ce4e7c28542df2cefd6b7abe5d1425e8161b46ee0a5588807fc089025340920147de11a32fea513e300984b65b4073b4b3a6a7032709be067253fdc0f7e70e84eb0d8916476bce60e28c0a4e83e616849c861fd02de0cbed415c5e215cefb40e78a39cd4af7342b72d51e4ed31f4a053c8199c1eb0036d9980097ac9360}
\pessHexLine{eb8e0b5270673de31578aa3d74d0b7ce0547667e21286a15ea25520f2ea53b58cba90531cf703301d3c6b240b234a6b30134619011958795390f40054f0b53ac9ac5dc72e1b2621217c8fd21add3c1396cb8aea86d542cfe9115502e6222cc3e371e0e00b9f2cc83c61fa00bdccd060e52ccdd87c524a9f29cbcafe57a511e1ddb343cfeea01d845e199d48438089f600253e524bebd21be17696c2f20501621}
\pessHexLine{1bce169ed0b24a43de27cb9f11fa43bb2babc52dc715c4f1e6ee76b9daafa256a05f84106eaa1426b3c2f3e5ae7b003181db83d2b4cc343e0382a56b89a05bcc4a1ed207496ce48cec5dc2e051fd0026b343490727aa43d506b86d309306268ea106a3d124365c828adc0f0f402516eed8c38335332372b320f3e8545760ed33f83ff0af8aef659a6027580c50e060142398e62977a6eecbd49dc2f76a1ec457}
\pessHexLine{f0ff22f639a9ac4b7a922f08a00fa1468a6e88db40245c18d2661ae4a61a3a2000d0162b07145649c9cc23b41ed3c125bfa467446e08e8a8d9249ebf009e11f482a1b3e425a20d8fbd1301d8a681183a080edc17acb74399403f7860908966dad48b243f1a6218631c16871a4795759c10b3e1e26da996276705b70399b9ac024823dc217822741de12ec826bbb848ea63158eca7597c0e5316fa1f1dc7d51a6}
\pessHexLine{f34062002ef7a6327102d6a2733202564b2e9b98be2960c908e83362ffbaaa9b4af70fe6da59d50bce3dd9a1928655a6f0003c4b5e66eec565a853ed5ce2aed6b398696f81c56293e52b9a7979034839f512501c0455cf8aa1d2da5640b3412c4b8aa0f2d629cc1ff4c806fcb7cd8cdac5769b63913cc760c0fd66c43e9ecd661468f8705e8fa7d605ec34629c9363ba89cc01685a55534bab74805c5041ec05}
\pessHexLine{2c2a197623c28cbc5d39c9743dc2d52d6b96c22100ccc1037545025b581643561edbe5d1797c21d020cf2c62083a140d66055e8fe81bcd596345f7df2fd6fbdbaff705d0c0ca35c018509e95dc8505889416f0cf0a260ee81430715957f093641079a1dc0d6a0defc0f4d8731e7809fb5e9405ef9fda4ce63be8dd41763a9091959a598808d0b946a9406141b4040f7fb172400335ab1d6816130b2701c4c0f2}
\pessHexLine{640d5c26a63a2b94d28eb34e59c5d0f01877603608cc0198252b0c3508768377678d16d6cbf33556e69b0ab0a502456022b536f15c78db00248cec702fd1c1b20486cf5660e9d840c9017900e545efcd4419867d6e789b06f31db60a3b101a8f9ea7a13c1c885a9a9646ecbe2da4b4f7b84cf6099d8575812701954caac9d8cc2a7af00ab045d8a184542ecc1b565dc53b4ad62b637a7c9ef9bee597e3ef13a9}
\pessHexLine{b8245850ab75a6448bcc2c59ae587aa6f6813515962983f3035be911aac902352cbca5620fde4d4b3b2944096209fd88884926c26b619000a1a1f70efc08df57b8bdca82279dc54f119d1308aea383c0dfb9ac26658d2c2e9293824b59574d813b57d109974b07c3754d75c1436e88a6d57131bc60c411b600829512251b10ec3a29ef00151c6d1f67c0014bb72ab8429a61cf2e06c42be7aa50dccb00b244c4}
\pessHexLine{e8c5f3f04663fd694c353e11ee06687e7a401f326a4f589fef0eaac2f383e4ff0a94ccb0f80e8b4d80cb28204bb8f70c73b740410068e0334c506d15ef85e12f934237eb20c3e9acfda24bc05849c17accb2880af6e3ace952c1dcbc11b603ee1a224ac1bc2e651402b5608d47d03382037f81c0113acd82a4cc1e075c35b2802febe499c500fbef008105ecab2b988dd342f428f270a419f0520fe5fe2ef9ca}
\pessHexLine{93d59e0018ed3695e82486ab85088f192c97cc3c02af5003fc7329752694791e16c56772d5a907c2cb4989bb159fc769d2a90d951e2bab77e8d02bcbb6c19f83213807ff06556201baeec35002b2f61265b1882e24f95ef53e29f6cdaa6d29e061f4c04401c2e7027a028f1ed10f86d7b16a45c3f07a687005542f1ed6430c2a981f666c85a3485c3299b6cdb78b8f9fd647e504d1bb67b1a8d8a0b4f09cdd09}
\pessHexLine{f82ed595d3acd6e1085e0b4f4bc1cd337bd384a230c41a5402f8a44c5bc966121f0f2ba23f6b8424cb3362ba742e69c1473063d4f06cbae199f6d031ae3c0de37c5040f140d8d256fea798147a7c2dddc1fe03628e4d88caf802d685eb59556999cac7a46356efd4e02a5dc8ac15f73353f58ea9ddc204019f342bf37059ad75f8e7a461e7dc7c604957af1543f160f6f81b9eb1cf96db93a179eed40460dbe8}
\pessHexLine{3a97baf48c331f5f5a0382ab5cde8cb9d1afb0ac180b500209c0dfa6085608d72e00dc7be7d962c9920c88dd4686669a9c898f33cb6b03998fae2acc1d87974024140cb78fcac40e68cc84e00ee571217055a556630aa015625e4e4acdca3ef1068205c69d0000415401d84960b5205bd921ee23ca20948aa4582504ee15c118a0c4b4cec504677b57becccadbdc09b1e704ada700300ecf66598e013800460a}
\pessHexLine{ce1aaa0b3cb33614f22c307918a280338657700ab31b115ded5940b76a0f1b318719a6da47a07cc11a5295957af1df52f8c6722189f5b880bf5948a0e6c89a75c0273c95caca4402062ccfb2e86155e4fe660d67f398f600d7f8d4e1b91019f1e605b197a51fe00c3868c662f00ce01ebebdeb080cc6e5cc4ca13170db599d97f9633dc89c005e0a508dccf4d1ce1d0fc15ac15c6302a4632d2638951c2433cc}
\pessHexLine{141c781e16d915abdd427d92ebe7c59ce484743866eeb669d7b28de086a5039c66e046d885c61b008483449205b1aa2e8089c80d342f3bd6f4b1624ed02851764067ac49c40b1b22060c780def0e375e8189610932d9381c0691a03c7002269a0a2c67f4903994e29cd0bfdf2cfa727550209dc5c33dd3ed3c268f7ea4350c57488dc572005d5d72cc946cbdc12be0fbc0ab98298f90c684e109bd7c935627b5}
\pessHexLine{602b773001723b0027781cd3d2994f5dbd6671ea2e1c7c2b936c4d061cb1ac0d9b1b6b00462b30b22a5e206bb877f1602dc91b5e93905982314726b502c82837d8b9f52c378f6f62816a87c061590093556cf0fbe66a910b04f2bed483fb07006224f1bb4f708fc1478017221b1deb503100e69c8b03c9579dd110d1d183f75b960d43c33a216fb5acf7c4a927c9a8c1f46137020a9758fa44a934d404ee4c9c}
\pessHexLine{6a3ce9c2facfda09043f047f5742667973eec06829f484cded3cf4e3c80b5e8440049fa9b93a0f5fc9db3fba97ca8034391eb101e107980416e70cb21e1a3025affee069dfdae6659e9cdbc39431c1967ace2b3e3cf7576d653e8c43a0535eb396a766be9e97505b96dc844a21a06ccaa99c0d4b7064ad1e16f83d44fe95a83f3a0f9f521aa027221d6284e2c5239175782d4bb1b0964705620a9af9c530d4c4}
\pessHexLine{b19039ba099998bfefeed7cbcf697d0467a28b9b4c1b84d5ac81340c93701278770ca50482480bd22f5be18162038d82230f022807065ca6e581096fae19fded68674411a0c053220a34a925b899914cad88702dd10384033e25f8516b20d3c6d2798f8121408e3ecf4adcde0aff30a2206bc0c026589696f0a6e66678583703260d27eb1a0864c1bf4a669e80b671b195853a53aa18773f2bef980b2bf4e50a}
\pessHexLine{6cdcf37406904de19d16bd3429868b5b780f030b6d0bb043c0b6021a9c8b008bebbcc528d91971cbfd2101306e89d7ed3e334dd0684478918c60f115b0e2c6ba6f56c89a80924095ababdc1b6131472589c4cbaca4cd4d61fbb5a80a4709179903029f761ea0172a802007176d4066e0d059e85d3115bcb34217ab9a226289cc2ab12d4ecb3bb20285a78db51e34c5202a98a699766079fd83c65462b60a30bd}
\pessHexLine{649a9a055d133d55de5dc08af600dee763ed56d4b0f970901259bb7300ef1e0c3f156e0b6a6efe7395260662409e45f440dbdc872dacab2359e191950ea5af625ad80f8b8f87254c1d33d9a05c540c09ec207b49a1f2161367499e100b4324d7b5200d9999fcac4a6859d18d5537eab4b0477e9a15ff80932b2fc81aea4d7acd8278cce24290e849e7d85870bbe7a11a6dcbbccea818de35d49434665adc6e85}
\pessHexLine{f6c4e244cc8866de78444f8fa9d395f9b4c979407aa558fb856b45e89fc5a3b87a59080f0b489b2f2c1b3c2d9414b01d1f3892156c4ba4aa87db06785d8c76dcdbac992596a2ee4c7f062165ac33b577405c98b8e6f1134c739951975d74d87b14a1259460c8a097bea994924c3cce8cf0178138034fd37966c430ad2bf31622c5a3ad41779e8b9c19d47f3412dd8393b308d5bd9401e5a5423426c03901eb09}
\pessHexLine{9c7a64e9afc2d5d92a3165f4a170a10d38c638fc6700e438236eb303779246ab93c0ab227c7b40642868e445108da7a678d356ad2a710ddc5b663a36f8d268b9d100ec9ba5023bed53b2deb67a023a594f9d650cdb70e504eb62e14fd6df1791759761e9886e3e939ac05224601a8f78c20e873a6b4a4c4b1b8de90a28ccb252299d07abe115c46ee030e0139e988d0121a1242aace49a04e836f0a87009ce7c}
\pessHexLine{482b1d17b9391fb423448737f494c4b524de87c1fde0c02a1c431211c82cafc8915cbd603ea229f0a8b571c7580fc5130144595bf1427923eb14c35d50a0d2ac79c44bdd920443428f185bf812303d16b64fc6306d05ce8139c319569b6182da467fa1e0379fbe6eaec0dc9f6d60a50c96152cb54394a945ca5a01681010812360f15c37843b0087807946b89f0ebd62e95dd2970be51e2fe7b3c010e277c37b}
\pessHexLine{77c40809e61404281e577aa42b446c80c53ab3a64f602dd5a044a6b331cc69b1ea12a1471e872bdb8c382c55e93b4b9c408d789a0c9102f8051083f84d840443e5f96fd62dca5035c48f24a40a17093c0e53cdf3ac942c849c4c0e2b2ad23858d0a95505c65d9bd3403064867ab843abcac48c20400b449c7a89c833a0b4f2d2be4ac5d19135b60b5c5a12a0dc3c7fce23a588d05173893a8395822c22a6c0fb}
\pessHexLine{04f80cc3eb852e13cd1b430ecae99800908fe8e048e323eca71ac00ae00b982dcbc8a4e1501f234b67dd68840fc09ed4ad6e02d0e032917770b80742592337b040b3e2d98f1240d5e0e8b8168c301979309db7c620ae801d821a832002da34cc2a2fb0d1faa2effcf1a6be5ffe7800ab0c8fb257a6ed1401df9a49b909ba2b33960d21007d83e6553999b741dac025079e6f054617eda2791d29a2c152c22171}
\pessHexLine{bd1dac8dd7a2395eaa8680c8da76f059517157af3367376584321ed04b3c33424fed2e1adf932cea088a9a14af840026600eeb50eb15149957af985699d7c64b44b814c03263860b27aa15904ba6915ff4a13f2d57bfa7837db0c6ee591983397836f322af2cac1a4259254408800b509c0a55e6ba1cb8a9c30b7680cde162b38b64de5f1fd4284a1e349b655d782510c0168b5bc2cbf91c41a7243863e7cd44}
\pessHexLine{75e3ede18023efeba98537c67091fa1281870b6eccdbc6f055df98e71b7998902579926e3cf8cc62b2a1781826c30e5d1db7cb8c0aac89d8b20817b9f95f175f8eae3b1c960dc11b11c4a42eca0022b02a39de42f50838c24b54871248e00b16c6db9c25a3741ee0c5201c5d22f34d5aa5cf6d7da83fc32283f7f4400823ce08c46644ae2412abcd7480dc0c7acc62228875a05f1e4836b1f8b98e701faa5c24}
\pessHexLine{f6615fe3c8016aebd19306e9d720c44cf9013b81e11887f0e9790fcd50f458955681ef581500631b114c035c7452173906e2dac7760ace068b64751b9061b854cd92eca9b0e2b24c0e5fcdcad95908a7c1b414420e4c9ac779228bdd80a15c2af9af88a787453800f48424260722b249589d15d71e24c47b669c43858ce4b5182016cccb047d17017feb3709b2978a3d80b930c1946c74c3ca3734c8f0502b98}
\pessHexLine{84544c79036e80534238e375bb3a43b656b63389b37726dfd78bb4ea6dfbf7564eee750d5c73f0d9b20683e74252e9ac5c0c6a676d0518cb857b2120675e0c801030c65b2e3065de1a7089d4cdd1ae91b9b51d485721a87207956594603ace29613dd035261e58cad96e31dac0375c9e14b967de42572c629eba58f621c287a767bd0cd3115a782f065704b84e98982b1d8b062d05b4063c036967e95a0460de}
\pessHexLine{396c88883111173928165a393894cfba2a86b4daf1424a9664873b97315784722a540b4308972a335353830fc043768d8111f89b8b04ae16875521581b44023e8058a26f1075e61a385e7b19799f0773b0104b436009f70ca2668b0fc392536665b1098187c8be06d7814386bb0813af8fc547895a8683742034dc4e8935f386520b2c01ebe475c7000f51f1c231dd26c46c37cb8f2ee102e074f07cc2588f50}
\pessHexLine{69877aa280b911c6e6794916f06554310b8e34220d77b895856f2a789f6a265dd081b8c7fb63b03fd69a4f104507cf629c098c100e1806d3c0abe18bb838e998c6ac5d67c51ccc25f8286fd03e972e782077a49692ea89590840cc06903299d64ab1d9f2c60e1f0ce4545eb50448c053d12d81c1476e236bfc6a450cf3220fefd33035c3e554280a57eb32c87de17569b234fc24e00b1c83768a6802144d3287}
\pessHexLine{d8c24c13a070e1e785bdbb3d642a04b22cbac36d450310e0b8660dbc813852e0ce1dd3b92c20b61faaa871d7159e1fe47338559df354bcde9e207dbd5c1c5c82cc9b3eb97bc31b952c0cce19de4f8c58c92c2e20ccd481082288574f99e7b7818e861d121ee0819bd713f236158e8ec5691e1b4b3103c5661af480ea784b14af2f87bfab884b88278619d99e190ac3d51752c50e86e6f294b87f7c5a5eb7e355}
\pessHexLine{c21c10922c00b3e02d275c23341ed3d8b952883fc570640e61b081f22bc9d37351a0996a4cae8de72c7020225c473e4e8f71ccf809acf4d1781480f44ba8c20b5f2ab4a5f1c859a84a19704afc8b6f2d5916a7e165f595b775cf483bca6c2870c49a1720869e1084f2704b146b87ab2e8cd7b07826d152fd8041920332826be6d1642e25eab39c60907590f37d309625b2b833af09f49df73ac8022d89dc88b4}
\pessHexLine{82671cb9c3113d2f7b4e8e85efc4b658956665ed2ad494c4f1b365c0459585a85839aca7aa1c73082acf1ee35d80a98a52b4fa147a03d1c5e76ab0e9cc15d886c794be58e2c8f1325e0c4fc20620512ad7978a01cd006a338640951b1159f2f4656fa004b106661e050f6c490854e7458ff851e00c100e6599555d783936f77345b70aa09c37d57a602cc12a7201e092b522357d19b036a37534f3324f120d78}
\pessHexLine{43093e94f75fd6045be32db6954b20084fa24127590a12661a096a1da2701f2afa4b6935cf82f829819b9c8ae3b45cc205cbad07df40517343f406df63cd6953647082c5176d66bd7893e123046f02acaa6829c17501f9e6e4bd6b9fd3cd7a510ea6118090a7e858a32ab11e9c14f8549d12cf65f37c0b3802381ccb5a1a40095012d6f96342b8efc59d3ba6b497789c494170b46135452526cc7367d1b2f61c}
\pessHexLine{2f46e7a9666ea15916d000c8e1aeab82b3e006172f9e2d67a46deaeefc046539ba87189805c22aaf080ad08aa1302b376db981caed1eee74003fc1386bc36012a64a253ccb863511dc942ccc5b5f1c407d4470cb6bef8c933cfe1d1dd07064b67f699e05a630a2b5338d924535800261aa993772f29a32f89f337638760c008cc13a65b8d20737dd595c321a683b48234b0264a6c6f2d841e2ed0b84c399c5dc}
\pessHexLine{aa31201f29857949f8732f8d576f014ec3b260e708da5c2b2a85c5ab1273ee2b704d66ee5b17d5f06c24e09be1dd4fd27019c889596954911150efa3643278e19a78894c96041013bc99a0b306bb64620c5e832bd9b20aeef536db016b3aa0853c77b6f344eca9edb1083aafcb4174e316582e0d74c5aac47de8ca6b2758010d433fec2449a0d1ec434cb43e268e9cdba91e849ede98280573ec11bf0b22ad24}
\pessHexLine{3135dce64cb0c48850011328057e7aa81f3cdc27ca7d0f953d489bb4796a0e1f92b4466eda04ef8d5c5c80304c1dcbbe33c58f55e6595d0494b3169835536303a0768aacd2e13a73d43a6fdc3923756375a7556678a88745a45de411d55a7bed5d9510798f6196acef9a793d97e79553c6f2263eb832c1822c967bba93b27efc2d5ddf1f9f02e2e96a660b182979a0591aad58a15c47960fcb434d0cd823df8a}
\pessHexLine{9094a58f0c104f500ae2a0676700e89fdaf2735baf166544227089b58d1b1bc5750016cc181455312792c7689be28d618019450c759693050e6dade91e2c6f6f3c339a7f4e779f7e85d09bc3bbc780d9334c97d53403fc17f3cc888a80479b500c368275736d2fc30dc20c4202e107b620baf7e7cecc6ea3fbd8ae474148512132919e07c1f1555057cfc327bceb1c03c97d00ded845b42f78a3616269b35e40}
\pessHexLine{65104ec48cc0632ccfb36802339278b23ac05977cc88cbe440f0f999d72543778a4fb24b961903ae3206489425c97977f394b0fdc1b147dfc88b399ac26c280930b6c94eccbc4bc94a40b410309f30cccec5276b117f136b8cb2e68f462cd4e70ecc6ec48ef8b3468f81b8a9ab630de70a57c58ac8c3e58adc778db904201716c16ca1344c29f3906c6386613f9746bc432cbc48717d589a3b40c1051c1357b9}
\pessHexLine{2525f1bc123082617122ef850a0a86884f6d88ae814bc6bca8181edc82e6c4736b8b3f034f5d3faab0c395a3006ae57883293ead70191f7a01b40087cc4ac8547bc4714d365413ef64e7e5480817f6a08afd89a84d658f87a58983ad55ad04d32f9b1c6ee4e6950b4ce1412cb53ccdc3ad0dc9e82b00f29de01a1b6b5ac1abe884f11093e298c5f4b8e00e4fde8355c21f0755789d9f6395299021204f503d03}
\pessHexLine{fb53c30a3c2f79196e25a82ced067f0e153ee75976a7ed26cf12948881651572a0fac4eafbdc9fe73032838ff98c307a084b3cad25bd0cac3ac22c5f2f1a53cbc4b4e891fc452b79f77872024499c9b4c5095e81c6ebbfa2a831d4c23b92b30ea163ee8a7205515880132786ca7367293702b777cc3f3a49d0795631f02622b0a1c69b88595657e383b3b1004df029542b6db84e0d96c33a6f80c5896795a1bc}
\pessHexLine{9322979f0f130a11c963cc5e6b80f79e244bdd21e220f6c149437910f9aa00b681922a8b80c18b73a05f9137bb011a9cdbc6d88862cdbdc305421eaee7457b60eddd5978e108000d256a804860ce2ac7cc730a05ee47e3e7a66c87ffe659678627aba7646d2ac46cca431db9525073603f96b3e2393b0c0ed0a5ad982935dc5f0fa2afb505db063923008193618128ae3d97200f2e041a133a88fb7ef9e5b4c8}
\pessHexLine{01738e492f017a2d17b1784e43c049c32d780ddae540662a5c8d0e4cc361edd2c25d3a9ed600389dfccedd99be7650b43ea3bfce72b708884c1ae4e633085ee2753cbcbf0a20490babe0e7149761a93f4a00c06aded07566f3e2178ce6fb94afc7f2da79234565467d4829fa0c7daf4cd98f69b8c3b0f02e30cb2b912c2f40009007fb5636b7a1145bf467e8182be0b4cdfd06c3701e2487095ebf93592f11ae}
\pessHexLine{84576671075c7af81c095281af92f80bd378f726f0232b36c532dc1700487e6e027963f1991a15ace4d348a233cbfbc2ce59be2c651ec6689287f4fa060b63fc86ea91a296cc3d8bcafd4d7f8efcfd4a20fa36d5835abc96760befa9e1c95ae1862f33751b3e9235eb44e706b522d267ba0d3c9a60f51659336ffe04d789738286da1107982254de540c740dc32ede8197812c0722960ed000948ff12bbdb2d2}
\pessHexLine{6c6b5e688d70e4856565875ccf38955d45e8e597c7d79b196e7c261901cd58cf04be1a581d718905a24b648a69e18e1797b0258b39c0d1b2701a73b541a9daa4c0dd599a53a151c506b2c57b8d540f802b5ce284f1336b986ca23a16c10ca126de65e5593557ca506aacc38dcd7e52e83667f9ddf2fab783680f7d0b88be2c23642152c13582f031b195d45201c215decd2eb8c46d0493c41a9793432fda1b2f}
\pessHexLine{cfacf96c1cdaa698ca08520b9e15ed80265a06f68d991922183856ac740d1e3d78cff3668853983da042de4766783776ab2a9edb9c3d9439b24d5af450bf88f7b8702929f172723f9ca8555221aa93d74b5e85adb44b9d3770572579aec672bba4c829a1bbb223872b87a90386f23a154403c40acd1bdc0ccf67f3d6f02474d02e83a2b15453e26188ceab9b251c5d1643b9bf0be43dbe2340f3de397a6f495f}
\pessHexLine{0ca2d700d5ea50db1eefe3783b17ab0dd9a26d06663409c8c771631868d59e5b4cdbc93c28fc7178350e37c8026d9aac05a6ce8004ca8e38c4d334a59196c187c6c43c3c866a6e9c441f2deb41ce497cac3c34017849e04fd9991622ba12c5d5948ce9e03708f0cc23ee22172ed256d642cfa0dfdab7c44a9ab3df380268000e0d0803263234cdd25bbcbd557bf8d6cceb95a4efb1d98c39c5d04265b8895731}
\pessHexLine{87bcc88bdbd073128f437e6689398409e025d81ffed70de613dfc7e44da358de90db1ece66208168f90bfc208bbbc221c22ce7a49d5ec2131b9c0b46068085c9f33085162b4f2bc8a4ab40642fc32e10eb50f0b44d93ddd18c322bfedb2226c51d651cde1d1ec1acf0e6bc3b4848eeac0070672ef228d6d62e3c966d0af7f204cba7b8da39c8bccc2e970c703ca9343f5da78fefd3c7e313b5303cf2a3c44bf0}
\pessHexLine{9aab953773559e2620b1069fd2ac3cde7896aec0283b2f36d2ae81f380c375ed266df1cfa02e9f8f726bc0b081d2222f1ae675e18ee7553bafae52432527172bd035b775027cad719af749754c5f254ece938ee6e79bdabe9c9e19b2b0b1c87213a6f0f48a6fde9904bfaa590e1344899b0880c2129fa800b134cb1600417666e966e1cab4c081473d36432e7f840642119406b7f03cb853c0523c6bd0f19a19}
\pessHexLine{a0341e32493cf0ceab507d27c5c895099ebe4e0add80c5cd3d0d076ad3004d356626c0e9f06414af34280623c63b6a796d250b11b808606240a0004b40093a701ede1080ee1c0638147954ea872998e0c7869b2bdc0b0c2c93e458a850455698646df71e30812d335bda7198c19b0a34b7f394c305e28e8a02a3bf2287c34e95a9cb9a376b69cb4b95006a6c92709abccaa0265102f1b104d2705db314217353}
\pessHexLine{f5bcbcc7b35859f6385bb811035de0c5b199ca243605538002f0f9703f706d89fcbeb2e2a160354fd6d588d3d6bf2b02f3c89dcaffafb6735b9633b98ef3bd1fc32f803a1f2e694a946571c4d180b41dbeab23b9152030c600a2e408bfbbf3fb3706e8ddbd8fbd61314451c3195475fd556b6556ad95095340858a9bd181eb7ce006ba2ae1d7a80fd8702525e10bd5b458854c46d81ad2767a6ff66363dee2f0}
\pessHexLine{7baa7e69b514a3c15d782dbc711d6b5684ebb64e89a17779ee8c4f6c5da95be13aed2dcb43639cce97a7c73c57a4544e4525948b528a41b94d513c9885562cedabdb97c411a60bb898e047d31416c2b8f5042dfee911efe136dea7290411f4eb16be2541f9aed28756bab62f52b579373f3a2fe9d462a58a02b4ce8812786ce6e931df7ebad39fec2d6a48da0f8b7b6e417cfca091b1d1c222bf9b4b732121d7}
\pessHexLine{de2930593c1147a1f51a0f3196c7c6fb6714206ec6a5131897e6be1eea2e08c97941c48d89bb06b579e45cf4a1d776e35884da92186ca38f431150b8613e67ccbb6d0d0bcd2d5c5b948486f5fa744e5b89aad049504f4dbfb5e08a9b90dbe42240f1ad532b195a7b501aef76c4234dfdc3e99a1e2abc5cd808185645110ae66652b415ed11fd2fbb668bce6e03c541df223d9bdc4e89bc7af368aafa5a09710a}
\pessHexLine{5395e1ac9611fda984388a709ac0e128e390f1e934a5755c813b916e8ba5c2bbd1148851b8c73c63bc8b2b0da395d37e6c95074e04a6b7170e17014017409116e170053b508802b747f25b3959c32910ae670c78b708de7751e0ac48894f3b60a6261a866b8edd356d13418da478db9312d38a546352b440350bff393c0a186fdf967f5afbdd59fd9c5204b297a236519f4d332f260b2d6e2cc8c5cd57d2f913}
\pessHexLine{834ab60124793711409906ed26f2dba341eed78b9bcb30d70d221d656bbdbac7b34ba7db9541839fe542b32d84ac0b0d3fbb089c6bff88c18fc30e43c03c3f67d4bb5f7324fc8a10619b35e86c16de31acfe6a525e12665ecee9d79544727388b21745418cf36887a88fb3aadb11efcadc70edd34370113d096dcca058b0099adb0bfcea878b306ba9a347b0cccca51fd8b58d9dfe1163dc6c4f8e770fe150a6}
\pessHexLine{4379da2a807003b453c8f8ab2b982ca39d22d26f847768922b98e764b2723df4c7953eeaa3b9e37fad8f1feedb3d813ff9287e0e4e8b451b8a7e54b75323b8e4846e8423d79e1397d57c0801f6ec26e072d907438e40637b77f37fd6fcfa0af62d757091a964a4748f9085f3eeb824dd874fd50eb87214c153a3b3d81480a9c92639071ad388ee0f8c781b500fe5e6b37b2a9c23ca44466bd5ec8442117baa1d}
\pessHexLine{09578dabc302ba69d5a002b7d19c4241b163766a0fa386a7073cd5b228a2dcc2fa6d160a860a9a822125f82237d346d49b06e99e43a3ac40713ce05526e28eed79797cacafba2477e2aa8e41a26dd254104477da08e26d8188277a55a2103b56379c4965fdc3b3556c60189a09d2f48f8ff9db77373fff7c7a39cd8bb5fe94c23b8cbe0aad5b4691ce88b0755ad1cd9cb567f1d8e9f100d8a4c481359273d47c}
\pessHexLine{d4c747fba618f62d6df8436a763277fd39be348d67316d1cd4eb29f51207d097095835546d14053cf13aef29294d8f0ef8879f97b0ff3cdb314a7bfab35b0d93a75331a6e2a3b878a0808e8a25c550db0b68c7a64044b2385874d849e106f4d1217ffaf0e1e47d96f2991d293c32630a9e610cd4c45233eddd45a4a0938f5a3488d9e8373b2db53d0addc57c34fea3435daaaee94f0f82f95a41b31590c58d15}
\pessHexLine{22050b7bc7d649a98a1b2bebb88ce2dd0b8f659468782ee6617f3f31dc9113ef313f5f482d7a6c6a1a36ce0a2d54bc6c6d4321c8e8868e8013f269d8d3461d94a9c1ac45ae280a123d7e02dfeadf4ec642389392aa947817363441156d1d619d4ef0523c2f5a6eb12c61457f488a27cc69357627203cf10bfff7e7f671f1054fae8b2b2d758b6aab9406cba6a06d74c4572c34d228a27319878b31c6530eff0e}
\pessHexLine{d4ae123713f589f16e1d3abfe540de26428ebcb099a603a0f38d026cc0c8388de0155bc952826ee2e5981450ac248a5ae80da90fc4ce43d2a2bd3bfaa4efb6d22b5997685a53dcdf4a478743d84c1aae7aa5bf008374b8dd39b756a3e53cdb26503085f4a6fed10772e051e74cb1c2c9431e5a9d4adcc9d38c6f33fda7263b25a0885347516a48fc0b7341e17aed8c140401365a6b5af027c6b9eb8d9822168b}
\pessHexLine{668aff2d1e0a7a15e246d8d7294a8fa844ae2f13455b82f8cd7042ab3a6924c19e667d486fe1eb58bfbf390dcde528a7f7136f0a6cb69d7e0b552cfa4f4344d809d713a14d5b4a3654e89b597ac7ee0af7f8f5c4586f6fd689ac036599da8d9397b3bd70271249eb026a7328d1452dec8e18a8760da5450534a00021dac81dc04395173f7efca07ff2e61d9d7a8acfef3f7dfcf0eee415c145013d616764229a}
\pessHexLine{8d5dd945e9d6e37e9d688ee948e7e2286104c51a028b8d678d7534ed3c1028ffe5737bffe9f35fef7867dcf98402d879c781404d626b3842481e8da54689af693be2efd006ea1268e6d1fe5578c9b3f6c475f2a161ef0cb6305643e030358ae191f8d04e8dc2d387c568e7fe2d710706fd43afbd8c3c580911ddec1e6a66f836d87f1722fb709729096eb6d0fbdaa92ba13981328b5d98110156505118c6a731}
\pessHexLine{7307b650991ea90b028af22b1a34d42c1e1ff2f0e4a3cceb4e9149750acb0860e4a323231ede53b36af556c7787ee10694fad24e72821b154b112b2295ba15e0308f0f79e2a7f1ed3a7837ecc73b724a2e1cceccecca2c86b46e9f2eb89d2816112bab344533c0a1e2419d9b7ba8a2ec74c40b2d06ed0e31b1a9add1d2a0354d60a2f01683cc1a9d058b3b446a1286e8b7d2a38e6155da3366ebef5dede921b1}
\pessHexLine{f7fee50e6da143426106be55042b4842c313c7f51bbd8d2dcc61524c54ce4058147746295c1c89418d3c9ff8963ffffcf1c3bfdffcf5de923d81844305b9ad793c04d5ddf59379ee5a5d88133f3053a9a1cbe3d8385107c4e878445cbbd67cfc941c02b6e79f14ed1aa1a32850b613191681251db9265a2c1eee150b377dcc0d273f8774ec7423f31ab0f575c3e39ff4b71fde29081d3a9d1fa90f7e7fc7c6b2}
\pessHexLine{88bb37a72f59510d0878e9d10aa3ecb7474b82aba26a8ab2082e0ddcf6505089011f95348c5b4f8c7cbc819d3967724f99eaadee4f145e54eea3bd4329b21309b615c9e68d5ad43fb0b735b688bf285e6e82700fc958de1df2a260ca61269ec5250477ab60d50e3e1fdd8ee2ded424eaffc72a4f615dfb9a8277c11ea49f7544c5d9eaa363fefdc78f1f4e5e6b0b85ba8a675be16763079a7a2e5cd664eedf95}
\pessHexLine{83f1bfd1c29aa9c8289445cc70e25581eaf5f8f8bebdad83bedcb2b7c641227c11d5127cba57073829c28f1d0f4518aefdc41b5b10b7f24633a47aa1152dcb7c88e37f19f44b01e817bdcebf9e728c4af22a957bc3a981aa48766a3a2b6699a175451678c1ecf65c5eeb398d388dddf40e0ae7f487ba3dbe8c7bf16c832d7315fe10221b412c0caff62e86bd85101bdef49baa4161553f5bd6c616e0cfd6a24e}
\pessHexLine{0ef57988d17c19edcbbdf49d6fe9e951c19c841214e465aa19748f61a84dd7790e791d5f95a2e9a1d36b37346fa5499bc47c7cdbfcaa7ffaf57c9ea431343b8a2365e1a39751ae3a9ec3148745eadca67ed789dc58c3c3a0e05551d659880159f3d0fbe9dd61f98c777fac0d3a7f7621223d457650725ed9f3466ef4fb29e5d764446d70c940529ad21c855d5c8e8420c2e399ecf62ee5be2db48a882f5a42b5}
\pessHexLine{7259a3d0ce13705ffabfe2860e07eebad712631c411f222be407fa2371451ebdf4670cfb2fbffbe38972efc6f35a402a1bfda86231eb559c11c2a344d4ce5e8e4b4687f61c225f3637a294fe7eabbf2f3e63b8b77fb9d9a782505644c6af19672b62da790883201dd6317a53aaa6db22704bb622ef7edd689789902b6b3b9e921e1ff096eedc571d93b78227d276752bb028ee0cea188545a2a244a2e5fca8a1}
\pessHexLine{7748b42d2520cdc50acaccd60e7543ff9c71bf44db6f635a977502869dd4145310d795ad295a144411a35290102dada29309ebddd59ca3c335520e14c5c19e33e6ed393da9f96b87690b4f6062072b143ce145a32c8f8368a46465942012a6d06016dd7a5da7c46a1ae2f0e1593ff33c9b345a65694ed0a8fa939d402b2e7de2ea2b288abb9e2801e755b2508b9b563eba78e8703b6c129e35e645e10885935a}
\pessHexLine{ca9a17361e936633cb0338559c0b616f6536d43a0dad434051ebb8ea11c62ff8723d6bd0bbcf2a733b5c8363d057a31942e73d27bf79fe5432516850141883ca58830d11468bb8c8ae5c0a6e678f6fdd5b07efcb54c6e18f785f06371184c3ea595c28e06f66d053b25a5597b473f1c26c428483ae97a05c5dc67a026b1e8f39e797560ab45dffac6d3820ea98e8e4610f87d39f1025582f71b362d09ede5858}
\pessHexLine{2a20d59aac137072e371b8872a433b334f510aa6732f51d7efb57536ca5e71277ad0b0154b4d5c57d9453fc629208a98cc885167091e55c3fce880a7b1ce20335c14cff701a6b0129a1aac8a4b07fd817c2ffd79da9dcacd07179d8b8e429a6314f99e80d03f7df874fc2c4cd42eed0c05e214cef4217da340860aae3cf40151f80ada2c599b0a0f3c1dc4ddb9f7e072bc46241dad26b99e35f43d656bde6ced}
\pessHexLine{cc2a40998a38b5ed4a968e7a668121f827f589551b4a44536c5344a5569c0295d60428dae309fb88ebe7d05dc456c7402856b13669bb22ad8777e1e06a5c119e37aa1916061fca9235f041a0648a4bf8703efe316fcfe3f99035a0bae2297cd7b4ad29148c061cb3951345164c387a245dc7410eb42584d4f55fa3b7840fcfe343f27cfcc3dd9707859bdd742e3dafb52e9a86526316c9e2b8389fa2f2891641}
\pessHexLine{f1296a851d25b98d7a929829828c8fc7bb2fa53267358f595bffd6789dcb4c9bd2f634d6f61d140ab06fa49f3e2a990de5f1a0788e5415a74548af3ec84be854fed524e5de46503cb915330b8f7495c86e45e08da11dd41f4d775b1fceb42404813a66ebb5db4e15010ea8c33f3ceaffb8793f3ffceda4d2913a87c24d489c4a126b66657cad6aa8a8ce2b49c4aae88d5cd238aa03b8a86cfa1bf9bef1a15d73}
\pessHexLine{2b4b72dba0722936cdd38d334d5b075b92b9f0a158e8086202133bafc942555ef0557f9f10d7a26f58abef03c210a33e34e621bb757455bc5bdf6a8f2ba547ce8a33ea84c5d5e85f87432f7dc04c04cdf83d547e28beca22f01ad6f3d6c90778a8e7f4a7f6b7e3bae0e2c309740c6c4a91bf54f610f8e969f04835f3d43ef218867b4ab933ba45d8a1eb0bea8c6454e2fd7e70b4dffe45d17b7c5a1f2f461c2b}
\pessHexLine{15de5411e648b627dc7428305484139e4bf4b886b6288fb3590476354b3570509a14c28eebe111bf3de5dcb9db4ac6d1072c10be75ece2e016372214acbd2310275cce35884bca1cde53839db4b2d1457422f5e39f35e0c58fb4fa2d8b46b1526aa015b434e4ee04ea02573c0b3dc2dcb99599463484ca0eabcdb46d567e4ee9c131bfbe6e9e8f98f47df0091201420e59d1236990cacb4a6c071bd2e1b0c854}
\pessHexLine{75b43fb56f5154a552cee8343ef40ea8116f61e3f970190cb80513a70eb5d5ae14dd7041c14db4df713b59f162ae8ec2e73ab975da956654a5295acee313c35dbe23052eb2abb263ee49c0758ab08bba8646f72e64baed41e5f616da710a00ddc4c37283f2ca4c2dcb83037e417027af7f848ae4100cddddd03d91289eae1d2b2d67045e67edc373235b79b5b206899ee629cb8fedc981cede6f11f9313901c0}
\pessHexLine{849150d177ab589e5067d3aa21b2171a92ef4d3f756bfb283eb884eb3c7ab9663d35dc196653bc55061459ad85ae67e5380d568efa9fecbcdfb9221a1e9529434f3e6b8358bf85ab069724613cf9ebee7b4fedb48808026fae1e7814172c6e8baf894c891146d38f15af545849495952291143cec0dd5eeb0f19187f1bf37c6fea4f558a5798192b1a877a5e9902a085726e9a31c57dd1b3c16541636eaa2b3a}
\pessHexLine{45ad68886b61cd83e35d9c72aea91a2c42aba810cc45e31a33218725483315736c423532a228d58d88a3304c323a77dca93fbc98a4d8df7ff8db5deb351daeae3fcee5a28fa2186976ecf88feb5b1afde91e1b1b87146615621128d70cbca74186fa2e118047473bf3f1b6c260bc601684f4901ed3faf120b05359dae9407eb367c5032ca10d6b1b06191b37d36dca4395685f75dedfffdb7af7e1e7539f8510}
\pessHexLine{0f6db9561d55a906c1f1ea76139c0e8452bf8a476241ac6d2a0fb59a9563a938b07b8d873a407f62ebdf571032f232142a0924a0d9720879263aea52f49bde488b766049ac1fd5d451eba9235a7536c5371ebacab825bb3c6dbe3fedcdc0dd0b9f988079aff8a5b0a7b859ee612bb1e9381bc548dce3b1b36842a30adbd86e0a20097587875e506f8bb3ce0a887233d864da7150490dc9bd177b9456595c0094}
\pessHexLine{614214a7d0e6cfde86d12339ca0b4de163d11f1bea9e822c4a1485e984c85038d1bae96b214c3a8d52f561a42b541b96a3de55ac48d13414c335eb4a5c473e36da4feb866af053e6a77f64c5d0e2469c1e39ca8a02df14451fd1d52936a2255c2b6fbaed16aa0439070d2fbcf850fbfaed5877f34c1552145b9f5de4914fb7b5620c2940921c3eac15f7576d5494502b2d3e941555c1282e1a1f0298dfba9e7f}
\pessHexLine{6c371f4fc51c098d421cd84f9250aca7d6ccf635bcf28fa37f450718c9dc2c0e14b058d1491084e7a90f09c007c6bbf9f3fb35ffcbcda76f2eba77bce20a49df36a4f450fcf70477da1034c2acd449f6aee4260c6a1749366f8a9951ed1cca0e21d8c746fda7752f45685ce7e8cfb5f81b04c5250245527e2d59313a2f4a04e79cc122d4590d656fca0145f10cd7e60737e731e49ddf3615e705aacad1008c65}
\pessHexLine{d2b6a90e1e80740ae91d441fb9261474b757c8ac68e608b108bf1b57d793039dff3050dce2222473e7598436c4141aeaa21371f08a81243d60944be88796ac2497b0805f9c71ffc0dddd5b3190bbafc2345788898c6daac5d754e0b5a3eaafe885bba8524115671620718baecc487597599eb2326575fff030a7c614a79e067620a2d98f57fe82bc29bdb08817e635043f84c823f2b47855086c6e8be08200f4}
\pessHexLine{f11cf400e91149e665ffd37fdc36409cfbfc614a98704950e28edb1c0e41625be23f220b02ce5a54ec4513cd4edbd14bea87f0ad7672b4f9a19bd7af63feddcd2f3fb74f27724951ff18f6df302a33b838c73c391a3ceb6dccda9d74efa1044c21b66053318ad47551d9ae6fdc9f18ef5ce1278ab3c1f5ab4f8477af30b30dfacd4a76225e0bcbc1beb672019eb905056fdec6bdd38a2a7caf2786bbf06ac56a}
\pessHexLine{49f0a36b7b0b589147e740986c24a596bd75ea518cd10cea32a8c8f2c627e62a3cd40e1bcc27c6fb71ad3b2a931822169c2294c55ca81843166ee08cad5cc53541054bb1e3e17b37b70219ce04684b7b2586876435bf0d77a6616472d469420051a443df4408c41f2370894a8917752d710e9d99a81fc685ae15fcdc3c36a7b29fdaa05f95eb4fb0f330584b8dc2c962c7a5128248ea76daaf93bfe662135aca}
\pessHexLine{c6206499718bd5d13c0a24f40d1ea058472ff71157eeb475a15d258613b55a82e26818453a9283cfc4fec36273b6c2f52dfda33bf2d82a3014e977150a5bcf19ecb26e4e7b22cc92b00eab78cfe2db4595863e27c6d1a4f94cf7acd2509f42cb547a2d7cac3737f70f41e76fa39e9b7f0b7b0ce1482cc793a24cf042572b955928ccb5abac7ed8d83b60f628878ebbcea43eb3f6ce8327e2eb705f2eca4efaba}
\pessHexLine{1abd9a74f6a37820b86ab4f36bc94789f74c95f632b105abbd8a87ea40c2d9a2118a26f743920ae7c371a1f3f9a4eb2160c7de119f105d4cb837ecdc50536a5410b51a51b444d5b7f8a4ff1d163114a3e3813e9dd8cbf346bd57c553a91cf17dcbcbaea0c456186d5c9c272c53b03e27d71aac5335476fb809d577d5095db63db5b867d273620231baee566cbcf15a6a4f507111c3b4ab8b07658109a70d2c8e}
\pessHexLine{42f4164ad5e917595c09a5d60782cd9fde7fe40ef05ed52da4a82dfe645d688c46713b88d21d1e2b86c213be380982a4da555b3148408016d38408fa2ce5a9117f77f3fee697bf9caa15e301df03b757a20a414995a862c55a7dd2a1b74a1dfaa3bbf223f6a18ae53ac3d868740d2668dc9e1af0fc74b8b6b513942cb6af5adaa91f3afd51091fb003194a850a3b9eeb1cc82e4dcacdcf657b15baf10fddc9df}
\pessHexLine{f59b3ce37d82b31d80326820e736d3e9876eda3b905be81075ed4ccd6988baccb8a833dd36362d2bf1aa3c67c8cbaba47c28d94d5e3637ee2d996756fd1befab8ae6fc7e1dc6448a122ce00566e9bf45562e8aab3d67ccf34820ae5ce97bee5d471b1141c5f2e3bec39ac429b13c9c29c487888daa767413d6e735c2689b9bf9acdff9f6ed6f4e62807204882fada28c9b03ef6173f22ed86927b509f85178f5}
\pessHexLine{d5af9ab1098b57b40ba138f31ea4f16b39d6bb3f1f3e901fdea3c1f5e65620e0f74a37ef2e4ad1b483aa6846f2222908da26d7ba3b7696c21b9a6dd4dba1a016b3b09029740bac10d9ee85f7bc674ee118774d4de513bd5f9a53fbe5f4764d0864b755b545a93aed3335e172f4b05df0c361cf9392d6587158285dbc680ec11391bfa64fb3eee9007fee2c1e591988bfa53030cd806a3dd27622ea6295c52be3}
\pessHexLine{eb43513447258e518a8b46d83da4963dd67bd1c6ab57e64b6deb3bfeda878f1f3ffced34d674aea53c2a70db18f177d341702d87a983e9b4475b51905b62053a191608a2ed1256748a74a6a5ef30a72f9a1a27f74fd88d14011251643154caa38422f76ad6257018c656557c4e7bb72f4523cc337494940482f841fe0e533aba984e9ad1c350b26ac627b4ffbc60822742649a0d1a40818cca51ae4e339b879e}
\pessHexLine{fe685939caec7acf4bc93327f477371f3ffdc79bf3ca642bd2b3638983fb7dad8617eed5476ab814147a52451ab4addbccb894b75e1a260a440501e7155f399b4b83dd18154c7d443acd20eb2094bca652beb86e54d8343cc30751571d744d6f0a03600a288a4085f5b8e7dee999f3c11ae3c7776ddc2d56123a170b290e4f0eef42578cd18916f0d19ec19c9e226adce363d9e278010e4121dcc21a5467df7d}
\pessHexLine{97d9bc39fedac92bbf48a50d8636069731d3c3a148f1e6680f35d46634fa28eda4e8a51b5cba6933ecf842ba7ef5b9e7dfdffebc4e82a242b176c4d1d577986cbaa388bd3a0cf094d7318d3aba0f774fda66488ae1a19a2c2ee5e11ec387674ee45f3ef79b4fd4f69fb93522d0140523748845411d0a04c3568ca4526ac628670a59f6cd15cec2dcad8b0d44acb7c540cc3d9541cf9cce4f8b0ebebb251f0579}
\pessHexLine{20bac929d399c0c5d0b0c5d5bf44fb87d1817693923f71496b146e56476ddcccead950f1fab95cc069b10fad3f06c2a3598cb0dd3216026d04bf62a4b52db971a4f8a1f49512d2afe85ff0525daffe486fffd64ee4740b378d3b1f5aea9367a38e5e98c0fb34a83f6ea4c751fccbd5a475e869a240325cb18e22c16b27f13f6e3eaecb436dad8e90dd13b3bacc5b59159a1f943caea5d5d96552261c85100d5d}
\pessHexLine{ba6529b15b7f5821040ed5d5b311ce7a734802ea6fff9f27959831376dd991f43fee90b6b6c061838d818e33dd30623c75f21259c84f2662092152e09731abb4d74ee86b9e3afd66e1b61305af4f33761380750d0b3c453aa74fa974cae59331ad199790505cdac75c3108a5d97a7d2a3f9fd4e9420933d02b1eb42ab43656dcc99516b93db1790fcc5636e6ac14392a71785242583be4a67c7e5f8de38be674}
\pessHexLine{48e7dc2df6d4ef17aed7d16e1d898ac3f882f7cf284eb3a909a656469030209d25206b73a68e2696b96ad7c2be6a425f13fabf7e7e7fb7597936dba350439a483b5b84ffd19b4b1e1f292362abe42af282567199590cdf2b3e8e25fcaa20306cffbed37af3dbf67eac77efcec484bbf8ec4a6de9fc07b30f7fb409760c598ca6a2019de3740e802f24afc3d7742e6d1583e329617ce7395ebcc6a2e54f8442ff}
\pessHexLine{9acbc1d5901e8d748a4d64c43c085607113986b24146737aad37f13c1aff1da64727fa1fd79dbb746404968ea1d9ce971e7b3fd46e946652f78a60f481238b2cb29b1b3d9d8ba6466c34785e7ddd92fde1fd7a78c371633f15bb27afe4f910feb434b0d208a8c5eb624759e8a48976d025c88199d8430d5f2c2eaedf6766bf6ffff1e1f309f22f252136e49c170ea260071944ba50f2b27873522be1857fa961}
\pessHexLine{e39d310b6f6e1e7912b65ddf69523f7c7ef7e9e61c75532eeb5a6a8771bb187d4fc24e8aa0d526ac3b0423056f85ea78f1550e4874902b4f69dfa1d99ae2f799da3d761339e9b0292d2a90afa938bb11ca3324e7a3cf9febffc51af2f615863eb816558cc54eaabbeea979b86a5e6f3ff7db4f79d24464152c962f03356541dde62236db5d5bca163c2036be53427b8656bc80ca4ec2ba5e4477fa905fb7f54f}
\pessHexLine{53d0a8859794e44cdae8846336b6b772b1d1f1a339cfe1238ae2459986fef722988cea2dbde9cdbb574de42222f4810fed26b2a34989db6fcd0250a2208d6262ad89a0afcb6b05fd1d98000b77058425a2dfcad22f9ccd79656a179ce6e55a40c952053004e552429a46fcb58af3d33ec3be2e18d50af96b5ece7227116abacf58eafee159811f3481776f2eb5aa67ee413fd29baec140ac1a2df7aab84dc175}
\pessHexLine{77384476e55d67fcd4bec19969ec30e86e15027f36b4bc670a6f7e33fff5c3cd09ae34183f799b1a7b83429a96196367bcccb5492a2a5e4994b174c6d737118cf234039ba3baf4f553b9e7447bb36cf46559ed8eb0a7ceac38aca9f47f441d1c04cdd0a2485b396bf3d2adb4e78eeb9b98e8807cc5a47e5c1ffffaf9d3ddac2fae85f694cbdd3b8fce307a2c5d5fcde5ecaaf8d808010b4f44a352f3149d64a5}
\pessHexLine{894cbb9cc08179f174ce5f339134ef6b28d0f62040916aad3cd58ce3f240b17f457a077de47a57c757a1af20c4aa6323d8ab98f78209fcf2e65efd6fa3b0d1a3c7594a5f1ea54f6742a6b3aa673a9392b2a87eb6a35e0a1dd6b28d825ba4d54c186dd697cee00b903e9eceee9f51f2ad04eb41c989a04aa5c6dad5a08284b49c429ee0e2d4c16ec87aa2064ff51baa0c5899b557cee8d7528f93274b3aee270e}
\pessHexLine{43c3d918f70e250b68654ab00f91c6a3334fdb0507e3b6e6e1d0aa242e5c1453cff355133aa44e3e9d847cc1622390a7f4865685c0e05127a4432258a133c27346311987d86951afb238a8e2f639078e3aaffb6017aed535666c5913f227547e18170c282a0c8c63ead6e119dcf3acea4710269c38e62881a31cb17772af9bcd05991621eb390b64357d89ed3b4e3b4dc0731a0f3b6dbb66ba9a9d4310c3b3a9}
\pessHexLine{712811ab545c4ca26baf9ace7113f4d3faf3cd2f9f4e8ef83eb428145c79f9d6723985b4d6ad5b5a97a58f73e8e005437dad72d4c887505dc2cd4abc32adf5aa295d7a3f89e15081118e9e60c531ed8f901c09c96f25ecead137142cdee219113f0ef4f2a999b41436dcf37cfbd8742e36afdf1a6c69442dc5a46edd351311398aab0b4e2ab660458e41e91e73d635470bdaecc6366eead2cbcef6b104175328}
\pessHexLine{2e50305877c9c1537990526b81711b0f93dec684915ba06ecb22d197c5050b4a31944dd7976d91b737142a1f1b43b0e5d35dc91bc54f34e5f7a46a164b998e569af2a27eeccaa9864832588ac90619aad90cd79bc9f2a2f5d2a373e732450811c7d04298752bba8ef43ce61d73f18eb750a668182e08312c1f761498b2656aab182746be5f3cf2bd61550c7a3a657ab44b837602d1bd6620bf1be8f80681b654}
\pessHexLine{7157ac744cf5423116caf5d84d86555f3e8be3e5ea4480b35acadc83587ca3a1c288f2fb801c6ee8bde39727cee6958622f2519b4b93a1b84523bbe2897df9f8177b71277d87de569f021e0e840a7a1dcb08a877ca70149566ccfa28ceec321752dc061bcfa6290c135e3e858b00be70dfd032532da28d8e230ff77de1a86c152a8bc23f352072bc3b76be35ce894154ab18d2ed2bf6c20361b2d11b38858004}
\pessHexLine{01a78202127e086b6db1e585375beb0889d6d02302cad31f26715a13efc38ccf5d8a7f5a775c96c40d9ab094555ea2eeb5f7d4d62695e97f23c5cda1d8d8ccd04c02d5b262a1609120da50eb736f551e7821a005304d2386e652f1d32e0a9070cab2c8230cdebe104b12dcd923e1f4ae801051e09ba8ad847ed5e81734c11aaf8c60abe17d2fd183b90b6e7d051b1d85bb82a26ea3dc52b9367a27505c149ac3}
\pessHexLine{d05ae4fb1ac49f350bdeb34f783e420910fbd55dc18ddc703f8a6f352ddd5dd15a9f430806a72be368e652400e3c09e8e32d3bae9bc3c569a49e50485fb8d70a7f17763cb638ed905a9891aa238c9c69348acd3a84e5805ff427a25312af9bc62588195398a014821f997968eb07241da98d2e331ac109ad7c8d68df7887d4a4b8a60827c51f21ed72dd3c2ea1c28ec38b11459ec5dde0fe78290ee4c380288a}
\pessHexLine{8464b3fbe0dd5ca45e58a6516be69208bd52fcbacfe1e259f3b85386bcb6e88f10ad7e78c2d370a1e181f1a9b645d50ea15d58c8a11ef6995bc3766eb186a2e716a11b4f10b48fc746d49918e3c3e7f798f9bcf9fb7fbbd374d312421fcb3a83499922f5164c1945ffb78a8c354d2843c7f475e841dde072745eb6779547a4170fff4f3727d6302d46eaddd098af6538512021b09992cf18a827f40cb3ad2d62}
\pessHexLine{c25550afeb1d85fec5ac1451f28b47ff95affff8e1e472103301016aac848405b24f34fcae11db98acb1d8bc825676e200589b0c5a8d1d76b8983dec27c3d43db378fb975317740433aa453d7a68dd5d45522e0a1e0058158bb2c7787a0da7d818aa26a894bd4640a61062b6edf386ffea1af7e6e0e9271ddd032b7984fb62428d177d85a6ff1180127a5d826342f6a5f38a62b1e5ebcdebf87aad8590557bf1}
\pessHexLine{e87ff8d8c66979ae084ab74d705cd941f853eb4d9f54a47faf676cc445ade6519cce1b72a26ed7e172b10d6617e1bae18f32fd76c785690e25057c0eb5dd00e53a71e20982220523eaaeb13154c67582f21a5b87c23512c3be2bb128b4bf7422ffbdbdfb7ce278c1fb6c181b3b61d116831537b7af2ea3b569662f06e1e229ca64aab216ab40bfa1c0d316ca2bcf1cfd963b5de605a54121e5680536b869556e}
\pessHexLine{8ede0ba40cba8cf4bd3330d9d5ee12aeb22d09412facf8b400d53f5922f3ebf07fb77efef497dbf8f35b8ec2374edb45ef119153a66945fbb0229ca7c810794357c8c5d1b0680af826eaefb23a1c4a1c1548b915155e34fcbfff7cd2059f68a5dfc60a8f37caa48496974d8a4401216ea1d6465950b9edb9158cec53ffe305a1b89d88ee7903830ccfeadb76eb55013e5bfd324fcb684d3c90a762840504f828}
\pessHexLine{12e798e73cab8ec5322e1461b6a8e8e4bbebf90503df3dee42b6417f540dbcfc5392a140b7297f4fd9e8886745be9a145b9383c02e7d02eb2b96a388b1c7a788d19d817fdd65ff7c6ad4a1a1d13f2d42dfdb6001ba71afa2e553f80b9bed549c53c2716d711fba23e6cd3c263b2540dfc30bc6bf841dd42e297922f0884daa828b205752d459dc8e628787292fe92574a438ddf49187ac91f0861ff19ac1798c}
\pessHexLine{fdf0fe0e21d16a17e4d00429ac4f5eb063da51b15156a21133f63cd0ba1191ba1136c18f250b23f4b01011cfe5ba693c70351a33a2b048fa504ada8d384f3e6ade35999075300fc510aeb9283ce7d9da91a84cd75ab5ab66f27737edcf281a7c9b859859d5bedc4e782ba74a95b41b5e9b9d74ec743cb5310d324a9526c43e051c0189e9b647cc5d358bfb2ecb975b021eca2d0d7762a5b721286e16ded7ca7c}
\pessHexLine{782e2821383a51626e1860d3dc303d3eb6bcddbde454fee9fdcda7d33e2ab3024a59105f451b2b50be100b1d8a508e62261bf0375b4199378b1f551b5a4375806bec119a7ff9d0173ca95165cc6dd468bce3a1a23dc2a4435fffc5102f9db84b6042c09df4104773f483f3eec5d357bb620af77e04a3f88b5a064695221f3a24d4b03a8c1e84024528b55d1cb2971bcfcbee06be09da333abb4551f58a699cb7}
\pessHexLine{917adcf5325e999bc68886c532a25b0a5d62b2a2f19aa0a7a4d60b391d6a11da0e6234357b3a5e9e998f6e9f5cdf9cd79c2b9b5b2e717b8cb4f0231c6e9732044af81c8ee523a29f1d7fc432346019593bb173b545f4be66f0377fffd7bee69d6a676af5c80fbd8a8daf9ca3f81a05d9c868521f92045ad1acdfd94392c1c2794faef74a4edbf8d74de36273c62a9cd8dc3c3c085b1020ed8a062ba58c72b613}
\pessHexLine{2dcc68491a1e3ae9a814853c0c4faa4e51f64f55473d399ddfde23c1c48b48446477549b09904209026b22d2766611442b0ed962b12519fefa62b32085df1444f809af9cd24518ad46343186418b631d3d277d9d750c389b2f1438477b480619c56fd736163b65d2822a8e197b7ce57c2e6fc2e3488ad474f8b84dfda5e706bc6be72ad44d9d97a1b90a59c03c7d16f68c1bdd2ae1bdd0f4675e379f9fd63bae}
\pessHexLine{404f77327a5816fd6ef12a6d1c456f21adb670ade06d4047ca3411cbec1187a5e1510c44c41a25e195ea53a50c0fcce3ed3a37b44024381474b467c042c763212520192682c9cab038afe6b102e632e299a6626dd1421542f42dbe7407f793b2819cab327ae669ca4c2f489de8686e7811e470a86cef39799b9e53f09ede8f22044e050afec8f165f1ec1e6ad5c857ce6d78b3cb53e7656783f66be706a3eac8}
\pessHexLine{60f8d247b8ed5a6e281008032d6c19ac7b6662f9a17dfcf3cde97928dc6934212c2cdaac4686d353b7612ca6a29e6bf0adf4667dab11276fdbb4f510bf8c8a77cfcd6767f03ae80be22056f09f419f51c74323289528bdf2d012d088d93a1159c115573805882e3c21de9dfb33a3e617127b77e812ba713a4c8a92fa237db4c673a584ef6cdf47530fc68d8a07a38d1994615c2a1355bc55dad3d5e167435f62}
\pessHexLine{6b93cc9ac8b12dcc89e1172e6807fb5c441645b2267e1cad6d3aa9adf3027a4d41dc3496a00b7f3e6ff88b4bf5a4e85e94ab0f9d0ab437bd412f5a3f5860469ba87b1db438963e8969bba41ec4af6ca948fa53c0fabc610fd1b6330a1729ba1119d6a9152cb7b19576a80b8a580931461b7a0c49d8610d1d6edad169685edacec7adb3092f19f99b6dcdc9ddba811f08b0d277d5136e08c96035ea42dc854a73}
\pessHexLine{cbd3f0a07193b7577b5869458a5394c9db4b86fff1f434dba455d5425b45cb8ed90a8e86bea061d9f583b74f932e096d2aa4c95040c4df3c0faa3f84689e194cfeb8deff729a4bf4e72a087625d52ae6c81346c5572d6b0b27de16a2d8b288b2a08736043e7675a278a38c483d7579c9a067df194b33a5ce9863c50dc5d156e077b2ae733b611a5d967cf312354ed766572811cb6d34a9287ca5170dfddbf5f1}
\pessHexLine{d3cdbe39fdcedc8742cbf467d75883c0a1be6fa4d959ec3469a37b1e8ee3cc3b7702a708ae1579d7474750e265bffc87f54960e1c400323bf42fbc6d29acdee975163b448d0f415fd1926607d2d0cb251db6dd2b5fa63625d58548e97377d9171c7e5eed9650881700c7e759d17a350cef92adc87a6330a773d7486125ec86dd4e176731a8e3f68108d8ba66f00be029362e7c54283351f68cbeeda8a1154797}
\pessHexLine{33143cd6205a22ce4837b61891629b0e08fa6d0afd63affa9a49dc5e597d5b8f2d14a3d52fbc21892b0af5632d18b441d76175bc61cc03f189826dbc527b6c3847fadd461dfd5553b9c73ca7e043dab5ef832dcd7bb7b1256818bd567f6bbec2dd09c50dc6d4962cafcf33d6dc91485cd77d9edb06cdd3b75dd371c6f3554ca5e47a9855d2b61f4501109737b4c2e0edb957cccaf79ed66e0a13bc353bbe620e}
\pessHexLine{6f7eb899f3e4263bb9d1c44aa82fcb084e2e9e8aa618bcb243a6934fb110f982510baf2dcd4eb4ea208ee250e3b921eab1a908027dfa78624f5f7642981143199caf29b95e4620cf159c4db131b6bcbb2a92286b79830c13bd2e28485771ebfa9a19fdf871ed93a9c0e2a982f07e0723fe782bf0eee9f4a366dd8811683a5bc72bbb52146cf025d019c3b36f86925f3f95f3c5c93a4b4b39631c2fb305ede58d}
\pessHexLine{3f80c83d9ab66d287a266160259148359e371899e97ceb138b21f4d7cce8ede77dba387b1be52a8b408d828a8e89ab63f7edd768518c6197cd512a0a7dc51ff29a3588402a1d963d85a0cceba772be38843c23ae9004625c9b5900b92f6d7081358fe2548a82152e8c1da69824771e4b0988a753d1a9faba637598737f431bca7235a3b5685004137cd301afcda3298ffa6d39ea4614871a4e48a8add89082bb}
\pessHexLine{ed0b4a395c35937bef4af5a76bab88c87663a91932dcc70a8f587358318af4a782739775223b3ea28a227e1386d083f6ccb8ee34fd5ef8f2c46483cb4f245f17750c057d36dcdeb36d02622d683dd89f14f9ea1c61e811a06f0acf8243dbdbab6670514e13798bed45b00e323d8408f08633612f1d1adc6731b86f1311b4bc44873c5d7d95da3b5bc768d7adc325df4070f9b0aeaa48b4e2079638ca3e890129}
\pessHexLine{86645785cd329689b5053f45ef958c84c54145d866bc6e1a97b72f3c185accf084477da7b60ff45f2392689ea646146b7d57aca3c8443b588ba23d1b78bfeb2bf457cee7bcf48eae7f8574f19e2da2ad5d9344be6f052fb35132e0ba301d34db0bbb6fec583b6244b509b48cfcdae5f9a18d8f1f4e0a010b56ac02c7dab636a2594067b99b08db46a319cc368a500b55570b03f07a3cb04e21ab369fec3d7b60}
\pessHexLine{36f7f509f79d9289c759c1ca3316a10174c4c420e704cf20a417b9612c1991453715e40a0a0f683898f6da89bc391352290a13ebe8a7281b2921d199a899eda9d8dbf1b04887eef5766662e16157459560c6cc9285e15e3d9f7b5af0796bd92eb7deea2c82b24ac02314964400136de55c902252c06b5d24232a1aa6e915ed84fff4f75e39a57df3feec4281c42308056fec8a30796cf12b6d6bb1496744f879}
\pessHexLine{9e7168d8d054dedda1eac8fd8df64d11c479e53cee03bc5307250b6a8aea7ae5471bb09e161f4ce1780129c15541619e258e6c9e431523c2666b52f476dd11bf95843cb51bd632a3c6a833a20c80f049a2a2ae59bcdb27d6689aa72d3368c5560a42a27d6dbca522fed6e599b09b4eeedfccf9f1d4586a66411f31a109f7cd7d6113ab6ca0b4ac00ab48d3c25c3a4c405d33f557c5075d6a027e4279b99b47bb}
\pessHexLine{04fef1fda900ff5a8bb787455731d23e945fa0f080bc41f578b89b9d8c45e4bd89e30b50e255d1b9efe022e2b181be9661fdf2e687dffc49f4661eb7fa6ffee166be5fff2110f2bb77373f9f387490bc515788a12135a658ba8a112614e58908d83505fca29deafdaa35e765a983a769d4732ff58a991cde2f1f6f7e39ed1b4191df20334bacd89dbb00810edb738a718fd00e376fa46870f4695168c054bf77}
\pessHexLine{e76e488cfdbbcce6cd37e9a213662a1c5f0f79dae8cdc8787aae80a0e488c21f144d61de500cf760584c598539db8c7751dbd7d9ef33b1bbb21d9a403ab43b175676dd6f21018b0530ea4d381d0837746d2eedd9ac9334b78e1206d381a8a793f27de674194566438d523918ede764664f65a29ec95d9570551e1889215c9c9523b7fe73c3df4c9cd55aefcc72af9cd7bbbb51d617944b1c7ab943692e222cae}
\pessHexLine{08b377ded41f71dd5444c8a2d9f8d020943030e3d016548499ed351bfcac7b987abf994655a05ab320e4a4f82aaa6151dea66a1abc59156b2d4508035573d1370abaa3e76de31533f9e1c3fcfcae7dfcc3debfac53632967bb115eb45ea71ed3018f1e1da82ef18ec6172a62400ac4b1b7a9044d2fb8d066c30bd3bf66697ebcf9b70f9fee04226b0cb5a854d05767696c347388a12a11f5318ae61a901ba1db}
\pessHexLine{e4288e3343f150f0af0984bbfb94b69f3f99fbe41ff7a45ca5691db6c899a2ffa886022ee5258d5b3c2fc53e0f5e5708d188b345850697686336af98cc5d69a76d3509112f930420cdd2d7c994f122304b4844c277d0755257e3b2b469cf469c1d159f519d0aaf9dc879ba888586dc9e0e03eb1195a0b62f0d93335c5546698a3c29d362a0b4d5dbdee2275b5b190581bcea7cf57cce4260f0a155bab2b2a521}
\pessHexLine{9502dfc875146f230ee7e0b87a295a89a48053e857158e58366b47b73e5ffd9dde9c9da8aec077d493e97b2c63f0781859d1768077915d59bc9fecb6710456e869c2bfa935173ab24af3aa34f15f7f7afb5536ed1fdf8f33733c51d6e553e06e439499fe8b80fc666ede168ccd7c24f2b9a8b9ee260c237ca7cfa5509c67e32eedea197dbc997f5e17020a51dbc70b5f542ba881d7e9c0b60902dd8535019416}
\pessHexLine{ab30e11d919355a3d0784310b02a0ef5c70bc39e319b0b296e817ae76d2aaeeb4be12820aa6f84e65a107f3cead2836087689c10c6cad351bc2f1ad5b782414bf195d3b98c3bc7539730aee26ebf956e982326a3dcb8e214c4a5cb276b607d45ad1cce18b328bb3aa17445e511ae9dd06fdbc7933b670d1107ceec6c609a6b04457b9ccd8b4d6a1ac1d40a00d776a96bf8501bae998e921ec1f627de449e9cc5}
\pessHexLine{97c5391190e85bbc79e8482bc01eaee8dd53309977a11171e3ff8097fd540c1241107a0dfa6e8a4eda6057a29c6f93b9a73d15ebe089394f124e753934c7a720336076ad381d8d56c558414527d28036142d7a985f218cfcbaf95c6e196dc8418f979df44bacb535073adc4ccdca05cbdb3e2c36a7c8dde9932a8394c3f64150c315318cd7cde7eda7f5f3893f54e021896bb136fad1d7e3358e5253e38e5019}
\pessHexLine{7272ff4d3b712444a7ad95a2f346275e1ff29553c100fa2cdc8c6a359980f2aebe8e77c27a33a3b2d310710f41b1cf2b8f091be62adadb52e6c1cf8ed5058c6cce574fe81286f670d8a0aed2f47526f2bbd909e069ff44af3356451a00cc3323f9678ab017fd317e1fbd7aa5a6eba772a1ad794f924064242118e6b5589577021f2b34bb5a4da052caadb5ac26089f2d6a450342d50539582112f3ff6372f729}
\pessHexLine{cfb9e94464aaf65940944b906708c7cf84f9584ad41567ea24475130efc2d8292b287583939ebee6f80ed3bce7cb8eb1939d05f1e880fd8c62a33659e7a2d1290625eb00cea629cdb43d4407079214b78653d3a779edac0e659b7319206d601da948597ddf18fe985893c2b6828fd1c94bc61a518fae3085ff4a885554b67801dcde04e5f6d509f6eb67bb0c98d92bf64541766ff193efb6d54a7e75b80b0493}
\pessHexLine{916f4a94b254d4e9e816f3d8bf52657494765c3ba5fff6e1e6fde56c22d2d83b2d71d3c403534f74052634f9e9048a08f2a5c58904cbd5328d1f0d4734648be6ba3ab7fd2a45f42dd52f0d4fe946d5fe49930ac5a8cd8da1b602f9d01c4617f3da88fdb8813ca8c7047b2a98d69d867ded448e5bb06fe169dad00f2f3f9b3de2fa0ad16b1c3e2fa123d7ec15020436c24e1e0fcc1d0f61efbd363ea3a1bc7a36}
\pessHexLine{67b8de149f8a9d91c631ccded3d429ae6c97827949a9b30f2e7d100752021197de36859192c79b68be7a3af7049f05534ecab5f9a826451d9c962dc1456c2b71c730888d5b9db9eab47fc96e749bef1e90cebb764a3fadf1f9e3472e480f07b31326b692fef0b056d34e55acd92522f9e9a3c334c778ef10be174e695927cd659dba4a5da0a369fe71998c27e7f3cbd1867c794d266421aa9c45b036f60b33f5}
\pessHexLine{50d8acbc822f110fb2ec36f840e9c02bbf24945866a9a8422ebfe2eb2775771f21e795d0c5f7267bf1e2869a882be8fd021f9d48a9e82026af5644b1cd2002cb0d28f1ca541f5e3f9fcb084469a2d2675d05df087d895843368402f120979052adce261daf2a5c8b619aa32a3f2804cc2814f7fa39dd016df630d6cede1015d15819f4272d9ef04229a2003d061f6d77415fcbd2a62952d484f9575a36d5ab4f}
\pessHexLine{fedb9fdf9d5c882fbf852d78168aa21dfa3acde4d5c5d14d1e91faceac15d9260942164791c2d0371433d43cb332c6d5bbf9ae52fdb752e6cdbd53a21d317035561d3f762b6d17c59bb2061d2c4d016a38ae16a9a648a24774b9a5fa84a8c343d3f9e31fffe98c87e9b48af88548f1b847e4c4aedd950d047f8499bbe9475528d71f3418b5d8cd36b125134a52eeba6ea71cb310165be3d3fbd3a71105b8a60d}
\pessHexLine{d085a8672985c65d8168642f747e2dd5d71d1b66e18ac26dbda56e8f23557bc3a2a85d3b97bbe7193f7a03489dd30e510adbdaaca62b3d96b8fb6107d633774e2654d3b8d98405e261cc036418d7cee28c57e48134215d2cdb6fc186ce757a8a62109efac0747493f33e4d733752e742813af25cfc58cd775f3d8d0fa3bdfbcd59875ba3a3f3287fcb6d7930435c42c387d89a088dcb2974aac28c4f141d9969}
\pessHexLine{abf29318dac210b65c3b973ffcdbfab8df9d38123ba788b1725e583a62ea3479f06d2b2b176e3f85347bf4fdb652d62970605e25aad1820da1f4f1ea89f0ea3b4fbf52e39e5db94ea14bb1b5214fab832a606168fc546a3423e0d36214cc1ce5ebabd2f81be8d70cf719ec3e7342e7f3287d19d702f5ac22c828e952e02a426a51e219591b8556b3651d0b233ae5c5a2950278cf14aff1d7cfe31cc304c45ff0}
\pessHexLine{ed43ad63cc8d330c3772993670d08bb6a9b1a27adab482c26b39f20fa2004a08b95dbd6fdf7eee9f3041beb36fb515310cac51604074334c87b398829c9661f685c52ce06a4d642b524ecb4d14bfb6764cccc65c3b973fbd1f67be4462d746d370ca6d941b63f6519c0f3820358c5d844b448aebd193b8e614fcf4c6f8ad738da248bb3ab4fd4fcaa1ffd26ebead89d8004d9201d70d5a987094c0b2e0902851}
\pessHexLine{cac96b2ab8e2f85b148709aedaadf4ad8bf0b67ddd7dc5af3379fba9fdf964abe48e909008bff5d8ddd4049d164453205d1845ebac1cf58bc2dc04b92abca2556947a987d0f84ba672e8d90a0d8cdb828ddf8cf1f9af9fdf5196ffebabdeaf0dc6c71c4fa44a9d49cd713b2c303c8e0bda71c496a450a4bfa065893e47717f7dc1e2ac201d7761dafba4d5fa7da7f8f18e28a4329292b2134e72a8990e372aa2}
\pessHexLine{383d4e2f80d974b846acade14b85dd4e169a5056d38118d87ffbf45de7767b47f0e3e75ffe323ffceddb6e6bb093bc1684c517ebf714d7db65a2f2d7da1802c2daf034cc2b7cf7badd5e2552ad58933ef88b90df9373fcb5ede564035a1187c135f7b61ab54797c4bbe6a4e170206c66c3f6d9d41405e8c5e28d626506d70fdb6871fb9eb33bde7aee6e3e534333e2389a04faaf1470ac221a680bdc7036f625}
\pessHexLine{bdbbd68255d12041f25b44232cef57feaee7e3ed11e6cf304aa80a6299565a1ee8c83d696886228548e789972d88a1314bf05fac9a5ef43a07a551783d1aff5d277867e95275077718661a2c4d51318606c55615e931e51d59e73979f1faaa292eaf241823666356dfbf7df799dd43d210e7a3162a74e1c989b55f8e6445bf743a7c2b39f6517dd6b6b4212b1beda8c8a2bf6f0bd608197effd53b41e23e2f7d}
\pessHexLine{2f4109f46d91bcd7271343218d8bc6e52294a9ff1775fe3cca219d49c99068a64eb689cf3db6fff2bb3fbeb9b0de36abae6a272d58e9f007cb26cd8198b808735298c58cb8bb12f049c152c7cd3d56d31cf44f884c5d31f63d30265b317ae76d34e2435958aab731957ee04b4ed0b60ae5502d30842fc7e0265b5fe8e857ee552b665f308b1fdaa7bfacbfb63b9a5ada98c156a16a5f6915321816c614b44705}
\pessHexLine{94b49391fc556c558857de44283eafb69122031b8764ae1b1ee1ee9f96b0eec9ad5d1094d417efb4da3acf1bb29208fea64d404698c624617cad1605a05cde2b5ef91d0fa3ebc94bf895333944397f273cf7e1245e2b8d60e4b1900e17be0d47c542c429481332cb2830e6e1d1df1b181dfb2da495b14399dab5f9d9d48cb99c7bb40b4836a1c7681c85597ece34ac18305d8853f8555439366d4a5aaa847c27}
\pessHexLine{b540d329d38d4a83e8cb47fe5502faaca7c07b163ac5985b3dd4d9113dc47e62ad8e97b5ce481722c0340c7be789b879ac23e8bf4092c9bc7c1efff8feee7ed0501ac1d58a1c7a548e74e178dfa771cf6351da51a5cdb8c9f93434956813d7877825b7f4ec5aa7cb193cb022c9759c5f931043343cad953483a3d2a1e18aab7382ff39edc8e2ea1425239faaa4608ab5c9da7efd7cce26e26a13d5223363a551}
\pessHexLine{10d0dd566320d4ba45fa767648866a3eb42054a573d1d496a92ac74dae5d3f917bdef8b19146e9998bbf3d5193476f2c6f3ec3d0792d4749588bb996d19c80fff2162bf2197007b12f9fcbd96260a06d10fdf37618eaf150991678ae58582ffdea51a217464092d36897261f1c956833d007e8aed8a7978b80c69f309222345ac5daa9c61d96b31bbfaf8222074a8ef4240594098b0b25e6ac34a72f25a45a5f}
\pessHexLine{30874bd54e9f0c59428cdc99298e6b45caa7d640291f2303eaee42e7662f94e23175c23b3521b1aa73e5f77ac1e0b7d0ecc4e0cc2236a84330950b3abd2c78f9260d5b34b236a3a7e359bc5878770864d45e1abaad916e54d75e3cf2979ea3f3e68951158fcd5e7d2a028894842d3826bee77d101369d338ba0c2722b51a562847e45f5494ae7b1d8c67bf599ecce3fe002198c79341add8420bc7b743216e0e}
\pessHexLine{e5b1c81bb93e109160568cb414c095629545c553a6d1f67d36cc3a99c7ef5743cce37c41149574c692ef666ee17a059f54b19cd07c62501a31a5b7ceed962665e800a54d4e6944ffd2e45f1439bf4ce43c54a2d961d08e35c1188b9eb3706717385fb8930bbfac8155d8a4ab660bf668df0cacd66c1494f757ec8c7ffe8094ef795f5c04480a21e8b756610825f13dcd1e9ed7583a23b4283aba485a1faf6d76}
\pessHexLine{f3c06d36b25e4181ede5d338c0c4d92c76685dcc8e367e25c711a8b817470edaab4811068a93ca5eb869ce84d79b364c6f87b38de2590957cce252da371bafb31a081084e55a941fb4552360326c04bc3a5740c50a77bbadcd01bfcf63276aa1e6152bf1eda5efa4ada8186cb295d679b6f243470012be954ad15517aff4092537e45a43b55c5be681c2a9f68b0bf99a495c947347378bd8b54f0d33e4b048a5}
\pessHexLine{5303f4bd741ae89229d1890d93ba444514ca471ad43c6922d5b96be67017d6f8adb546d1a237ae22d3705e70db582897206dc27b43102736a15dc5ed15421c993caedcb6e72857cfe0a27c51495b29d1a3fa40128ddc875100a7e15354324fd8059b3835b1ed8502b5110473b0b1c1117b5d3f91f314de56dc0a89062db1c38b12b4d20d57872537aaeabbd2b8ce88b51488816d42a15b91a8efae88df7f6c37}
\pessHexLine{efce8326856f7423ae68bc89bb15fadb6a123b73551826888122b7bf96d0ce51ac9728abcf5e6cb165ff78b1c99f3eddbc7bf35f3e7c78f7b5cee5c2228ccb82b480467862d41c15b4e13b557b756b067d6312ecbd6d1a50c7786c9a47846b423996ebc9e1bf6999def74458b054b72b239ccab376cce86305230ab8f10e44d56e46b42a4244b821d9c332c236c3bdff7a7af4a3d4e8df4f9c6335a0fe086d74}
\pessHexLine{d17805fe214c1dc76147d5160ebfc6e997a22939b8324675dc8b9c571a8a9ff0dd3906fcddcdfb1f4fde7394d79c7e48a056b75bdf9d6fab89c6b7b54457e8c6b1148d081f7355c8f503aa078e0750c19ac71b934fc6fb8250eeaa89e7b267d6f9aef4ac88aeb43aba024b0a1a4673ca5559885ed3ad5f2be496150c918cb348298b61b62bc67ef39b9f7f5e27f51515626075b6bb3069d2012f39e0ee8ccd40}
\pessHexLine{c77ea3dba8b98843f1585cf5556d55fede2b97bc45acae99c28fede644f847b1d609247a3378d3a4f9c278e1cf5a6107cdd370b4526d7572a9a1adbec3e645586168e9dfddf3277071af8026746f7122afb62aca881b656c8d62f4e3f5398ae299106937be6432aed20e6202338531fc78f6f21f6eaaf7282476e5bd8cf6634123bcb3b595db7165561c1933e173a1854eb9c6ed5d32437cd1510f1d5d2a4f28}
\pessHexLine{891de38b97fcda8d7f5fb31762ecdb58464888d70eb1b01c6a112a5acaee5569467cac72ff0c848fa3b712824e44ee34b03f6bf8dfddfcfb9a77a50082a3027322d0059ef14ea0b452dceb349503f7f52158de7818c30b6cc7623385a4bbd8984a7fe1b8bf76059d5c399e34e2e190911c4ffc58656517048d015a3c334f851d41f0b026150966d3e7912dd5fa7bceeee2e36f2b8f4de530a5bb673e0507e169}
\pessHexLine{ba8f1bd94cfde2a075e1b547dc4da85d6c3d08340e1dc3e4398e0549692b76ad4fe6fa7ee97c8efea437775a5fb09d0bbbd2b8bc7ba57d7a060c878a10592d42e3b1afd0b659bc86092f510baf0c4005664659f4ba29dc91d20f50d449dfffcc54fc13f5425458c20779a2d35d524461506b35b0eac4512b4465bf2e805a9ffe2a427f37f3f33adcf94eef7d072f7bd92a2477410b4ce4314c37c5e8e33bc1f4}
\pessHexLine{8aa103edb81ddaa8bf5311c96f548841e966fe678dfb7fffd3fffd4fff0f504b030414000000080000002100b003694efe0700002514000014000000496e7465676572486561646c696e652e6c65616e9558dd6edbc815bed7539cde89922cdb6c6204de18459d6e91028b6de01f2cd0c02646e4482444729899a114a72dd08b62b1bd2b0af47a6f0a74fb04bdefa3f849fa9d199222653bde044828ce9c39bf}
\pessHexLine{df9cf3315951296de96d66acd2592cf2f9ef4a2b5752bf9522c9b352fe5e67abac14f9287b4ef29d4892ac5c3d2f78298a2a97fa79c16fb2a5353fc3b0ce0aa1ef5ac1775f5f5ece794dbe15267da38c1d8d0e0f7e415f9756df51a5b2d2d25269b2a9a43895f15a26142b9c2d65690da9a5dbc9bc0da78d44be82699b16a32dfe75fb2615ba9225ce2a8db061ffa090858285459daca4a5da606f71478db3df}
\pessHexLine{296dec1b61e45c9649645584c79c0e0e47a35214d2542296def3bde0460a56686ff1dc9b782c5dfb8b1732561b09b7de651b657f1dc7d218cec7015d210af951c496caba582054446e6251724c28a58620599da154c6e54b502185a935b6b19725b59c8d54e992b1c94cb6c825555a2eb38fc8aa32703af39ba610797e90a07ca24490385fc73653e5dc790055756e4722378a16aa2e134375696ae7e7b2ce29}
\pessHexLine{576a5d5786449950aaf2c4fb225d48712e8c6144901530efd2098b4acba2ab4aa49b0444b1a8e88f157da253baffeb3fff4cefbf957f905ad1a71b1abbf3d8f8ad28b21c20a14fc188f0675cd207d2b4f567021aa71ff0f3885ed307bc6c811683f76f109bdbf7674c956716cb5b33cf65b90260cea84032c6bb85290e36bfa1279c78cc9c67a85f19b46ab24fecd238bc7de260701bc291f0e5c924bc2d2790}
\pessHexLine{1b68b90d033a759a7287463a3df3b99708696bba9dcd7047ed76acdbc91daa380be3716de6a62ea61bf7080e3f043b59167d71747434d9766b9c70acc64aa3065cf13758186b9164f066bb8bbf8b88766735e0ebccdb767332b61368f426fdf6fddffed54beab4d3333d0e908ea317af9c3f48c464981bbaffe1df4e0d671988a731fe49b2445840dd43011e22313e066b82601e3a6b9d5b8bbb9177b4e0b747}
\pessHexLine{ebd308ac9d78cf3ad653b1e1bbe75b0e6a1c4e0a54f2d5b49c869375a79e485415d038fe56d879a5b6516e237e64cb6584ae9c5a1aa3bf2432ce1206caf1eb107e1ebb8306bd50902a71fa3d9f2eea3c428f2b28a462467b2beb19b15adcf9193fb1336bb26352b505004f19dbb7afce0035ea2cce8ad9fa067942cb27866a1b16774880bd0f7fce5c1398bb1b73ab456922a4d98586bb81df4d48114541ab6a}
\pessHexLine{871c0751071cbec65197bab267c51b6ecf36d27cabcf762fae09f48e74bf9c23ec845ce63d0f165cb153dac76cbfcc2ebaf5f4a457b63815e5aa75e1cdc0e214b7a8043e0f433aa075d01c0e49d85eb47d255fd044a00e6a5c869d86845140ef8b1b5e6e53e676542157a28d31b9839f31a3f0f6e1e5c4cd19467af2024b7d8cea2dbdbffffeef2d821c644e5e9c85b77dacf40438d1787af09dd0fac669f183}
\pessHexLine{a803ba7440df0779e0ead1fa0da7dafe046535d0c04d2ae5e6e6bb58ac4a6335868dd278fbdf7ffbd789e10f2bfc6871077d8147662f7bfe0a0d5ad84dbf3c914b4a4413f71799e972d25ac18852f1536d8a066d8a7bfd3ab8e95dfd3d5773b9f405c4cc8b9b3b1a0118e35f865dab1b3f57c6c0178f3493b556876ba57d2dbece4ef6112770c2c3a6e74434d48b7cbb32994ac6bcd39287c80f14df66c7bd89}
\pessHexLine{14f4de14bff97112b49dfa4be64877683cb0e0a6d7c04a3bc8183b0f3aa7f374c6d3bd511c15a21abc6b0641d70511e93c1c8d2a9d6d304aa8a52226035d89842390d2e2aa8d53ba6a19851fd1e1d164dc8cadc955307de99e8c8f334e83df9b1e1f05587cd94f7347e4ec56793b604ab1adc1b8ee3c03f5cc2d91a5913ee73347a5989815e26356d44543ff46a07f15734462c6a431e62a70c25c2c643ee306}
\pessHexLine{c227d2865436adcd33b8a67f549efe83458ea488537041307047a3f5060c2d337c65f40a2ec14b90434fb33dfde3731e10d990fe0d289dd3181969eb8a8959daa365ddd06987cd800af57850b21b079476ab17bc9acec15b415c29e9d6cf79fd8d2a632dadfc4de6c0074e395770495fe21222253df14b16c7f51b18ef76affceeabe3a69eb7e1e4d26dbaac33a6a10b317100c72793ede4aac753ee7ff80b5d}
\pessHexLine{cfe8faec023f7fc2f39ceebfff47b3099c0fbe77e60e09df2127fc46d7739ecfa00640532777c9225e30718ba691eb19fd997a3d357a02a7a3c7f3fe78d6bf28e7bd8cefd1abcf64dbb5a414de5002a7d3e62eb955fc6c9a4ad47c88a4c8d957ed184d6ebe1acecd54f3a7c0eb8bb645fa3830b87030e96848a54082e902c6c2db744f140d15f796471dcde71de5f027ce8727926cc3e246e6cb81ac73e1bc2f}
\pessHexLine{c5f69dd5941b9a5a58818b71ffe34fbaae70a167b9dadefff81f3ee06017b96bd705dc2a36b1cc724f095cf60e434f552e5b4b9f9dd2fcdba5aae351da7d043689704abc3b7edef618eef32a3b9d8699f325f45db54e35034a2d3909ed9ce29378cd6cb6c9ecdd8ed9b51e9db71a069cbb9773a8f38afb739f4bc309b9985c3d98f88ed95cd0559fd920edfd581fd08f8b07eb8dfbae122e68feb646eb4529c7}
\pessHexLine{8f5c0f5f4d5747c6f73678c25ca3d6871fcc7e15010d508e3e8d4fe16b4aafbb04794830beaeb927d0b54b54fbabc1664b026361d041d26bc7c2492ff33fe1afdb020ff02980e3a99e792434ce193b63a87a1786a28b6ae67d9c2d3a899692c329df7bf80a4f8f9b4bbcffcdc3028ca6763c776b7c8fb8d1f908e7216676fbc1e1bf58bbfcfac638e712b086e6c0f167731beef41e0fcbf6482f8d546dab1a05}
\pessHexLine{993dd669a3add26b7c8d34e6da5a75e4cfd3b627b9834fcb0a3478a5470396f6809180908c4612d079f4bfa0fe0f504b030414000000080000002100556309ddf5070000cd18000015000000496e7465676572576f727374436173652e6c65616eed584d6f24b711bdcfafa8dc7a765bbd2b0509166bcb81a5c8b0813856a405f6b0901b9c6ece34bddd642fc9d668140408102348ae01925bb097007180dc93}
\pessHexLine{b37f8a7e495e913d5f1acd582befde3212303d6cb2aa58f5ea5591aa698df5f485f67222ede75294b5d272a0e2f0e7ca79635521eaac9ff1d258e78f8593679dde3eeb8568e551574ea4df3ee70bdd761ee25e6f9f7226f4eb63a3bd35f5f649bfe984f65db3d31ebc3c93ce74b690eebca864d9d53bf6f89950f64ba176c83bb5aa916c9ddbe9a9f2532bb5d83ee51ccfc2be54a5af76083aaf30beb07af064}
\pessHexLine{ef2774da8d6a559095aeabbda3b1b1e42b492a2e2079d54ab650fb8c5e607cac1034f25343ce0b2ff985a3cec94158544a51ab6b5952510be7583395564c5dbf16ced81b29bf2214faeada4c1d8d24be32da7b32d0a291ae1585a4d393f3f30db00c4c2bf51c64e7de7685efaca43b3045bf94dac923d53f7c5a4fe00c5f35bf1253defa1e9d5a331223552b3f2333860b20492b3d21a149402cacc78a89d2a2}
\pessHexLine{de2b0c6280272fc999baf3cae8b0a981bce46dc8aba2ee4ae9788f35db237449ca911899ced3c8f8aa170fdfb86ee424bc0695bec21cc5e80d5b870f8d954d3fd5e5059ca31c54d16f353da79b6ffffa3b4a049e3ec3a634ddfcf12f3c36a4a46a31e88d87c5e2f1fec7075feb213d1f103ec9c1f39b6fff3e7cf253baf9f33f28b1708ba0aa1d660d0244c918bf0d1d7e42377ffa035da7fc8cfd3592ae31f2}
\pessHexLine{4f3a5e1820e81a220f693483d84574f16c461ef8a69bb7df4d957629324397376fffc5730b63ad2c7c508899a26deb19f1accc5ba11d86ec945ead07e74c7e8325ec5d3630976f72d73529f6eb67adccf09c9b965f5f60b503cec968087d6581e8421e03ee276fd2b1a89dcc1181545e2105d88fdaf95479998757e9b5b4261765c9423a0d0872500a24b45b9859cbdc8ca17e31001310b56001c44d2cd9316f}
\pessHexLine{5f31a5c05b399e47b3bc00f41c5588c69aebf0f2fbff447b5f55176bbfa2c72001e30195c7d16b1ad60414716215a6696b09ec95ecac3d986ec36bce1da1912a636b9a30d3217b0697503caa654416b5c262d04b8b343c35f54c9b4601282de373acae8048a54b89ac82705f8754d041b3580365b1b48b7d9bf74660bb11698c2086e18a0a8033c5f8ef1f00df34c87ccff8c5d05c2c5b85f9dfff7b6d4ab069}
\pessHexLine{45c954aa49e529892287874f57656c14a8ccf5cc5a86e5c1e2369397d896a64774f0f5add2d8af1a85af23054a809b0e211dc9b429bc5df835a5716f21761e7dfff6bb4dcee00969b29a84c3ec20dd143c6200f6362373f11f81f8959604b2b582f30d7b9057b208c497228941680c37204681edc08bea52d29b583f19719e8a4ad809c41a3d90a2a8a80ad568c6ac09e0b5d6f4898e54139740d18254c0b5a1}
\pessHexLine{4e2f95832b3bef505d084e1a4c98840b180d48c7c2021ab5a839467fd3696c35bc7384c2434b9002722179c85bb8d0ad41bbb7fb16ac1fccb9c8543a6102dc682bb239b4eee0e6930c9be44af06390bd0bd70b053b507d2f4cefc2e63bc27daef724fb7580d05120c324d9f41c47fdf4a16a421c87c1dbebaeaa524a4eb2ce8989a46a98a1eab311bc6865a32b56a07bd93482e3b12ac50b90ef19cc71ecda79}
\pessHexLine{d15c16ca3c727e1ab3260dcd4e5f32373516d27a3556bdff21475ec14a16738793628063aed3cddffe4b5b5821eadf4d05b7cd8ba4f092333fd4dcf95ceeeac8abe2b5ecdbc7d828d919125097284b4565146a6b3aafb1a83ba15b8c9d93afc4b6064980594ab086e2a4e68254812848bee1c60c7518aca06fd528b625ff70ddd34a53ff55df18663f58910edf5b3f7597fafff758efda63cdb152ce44a98a5c}
\pessHexLine{ea4b1c3d5a49c99c26d6637f2f1603380e7ef673b0d17c51921c3cdb0f8f8ff493fda74f57782080b862653c8e35f755f06cff91a6c7f48c57cd85f5e296e0d82a2587b71d4a724b3aac03282762618e853909db1339f29d8c4a745cb4615a60aabc312587cc63cf0c755117efe8debedd2214c0a57b7f78d9f325e5c3a4047c8c646dcd3407af1db33d5936ccdcac6982fc3c66f8b6f0f1e686b139e3cf5218}
\pessHexLine{bc1abe19c857add1a0348c51329a9136b6c975d70cc3af9a3911d937ecd51dde1f31fce12c5e6a455eadabb8e8a7cd07fa9f1f7ff409599c682377f345c4e2601f0ffcdc16c50306b75360d8d9c8aa921033596774146939de7644c277838a53192907fa06c7f75d5d0a417c02e6d3331f81212af65981b73bdda7feb8abe9b59cad775f3878e4de2011cbf7d772cdef5d7e4cc375f8e1dbad938c6fadfaa6a7}
\pessHexLine{c743727b0b5e359b9dcf0aba7761e8beed0efcf15e9a9d356df0bda3da4cd279544e2b50f797b2e1634008e3b1ac1922dc58ce277368d60f58abab00a0fa1c8083f287368377756488543aefcaa68848da9f08360b6f88c8464f66e518ca58d22fe662f0d00b49b7ed3e2f78fb79c8abf9e92bd62dce76d874f151dfed6de96b7aed58104ba40f8e8bb534e17d901f2efa00a2b67355a0e2253b53d274359318}
\pessHexLine{7f81c3b4d15a4e3030c6abdb1512ae4bd0a6672ca29f49f9b0d7803a1e2889e96618f9e6457f1f417366e43b0146332d448a78fba7b4e297ea3a1cf7e2cd585856ab42f9c1a2a314d68a59683223fb88b2512ede758cbaf118b4568b99b9759bb660a65cf01d6aceca1ec03411d7dc7624db486698c52bd7d9a287d83175914121508f17521797bd193ba7e0c3aec6c17d332f7613c47d8f468f17e5f5c3a4db}
\pessHexLine{7adfd339240d97e3dd2985fd86bf7daafa0e76ab73f229aaaa74178b2692118afac8a0e62fcbe43bd86846d890c1806bceddb7ccff03504b030414000000080000002100f92f44819e010000b3020000110000004b65726e656c5265706c61792e6c65616e7552316edc3010ecf58a39a5391727f7465c04b6021838fb0c1f5ca43278d2ca624c2d052e798111a74d9ddfa4cf53f2922ca5bb384092422004ce}
\pessHexLine{ccceccd20ea30f116b327cd153f344a1284e570bdcd1e8cc33624f68a9712698683d0b2c83cd402dc6e03f521331f836391224b1fc38e125fae6a9f84311fa3139049fa265aa70619ccb681be1b921743e804cd343d2383aabeab3aa126994228b721a76aae43b881d928b86c92771cf70deb4996062efec0ec47b1b3c0fc451b0f389f5b2c2eab4482ca6cb613a8429db6dbddd5e1fcc9fe16a837b563f67e7}
\pessHexLine{687d01388a103f681a721a5327fcfcfa4d51d523c59af72833fde1aebe5dbffbf070bdb9bc5fd7db5279c08b9610fc27bc7dc9f02414ea103460b955c97fb0103d64340dad84c6dcf36bfcdcb4940737d34ff6b73c5aaa44cb8a1b4689f2a4eaac8bdad0f2c7772cce519627cab3dd4cabacd4c318a77df2fffcddf8dfcb3c4ec8b3f372b2c871f5321784438def831faea64724d37515fd8d1e1342f5c76039}
\pessHexLine{3a862cca199ff7fe3903bfcc752d5f7bddc6565f88267149faa278437be3fe5e56f10b504b030414000000080000002100edcf861d1a050000630e0000180000004b65726e656c5265706c6179436c6f737572652e6c65616ebd57cd6e1b3710beef53d01b20d8459d85dba35b2530140535a2d4aed514285cc3a1b55c8b09975c2cb94a1c59d702bdf525fa0cbdf751f2241d0ec9fd912cc7bef4222dc9f9e3}
\pessHexLine{37f30d495e56aa3664caa81c2fd8fc03aba348554ce24c1455355f52c348ce0a52b34ad09b23c1a9260997852287e4970553352b7fa522853998f8899a14fec64a6a43a53946b15144886086485a32188150c932d994e4dde964361b0ba59b9a9da1f9974d25f8dcbae4a0949945892656041d7ee466d15ab1fffb840a6107e7767441d651d4484d8b7ec4de3e494a9537826908efa8aee90d8661833d3e216f}
\pessHexLine{2537d64cae7aa16adc4fc9660cd7bc7a5628910b92148d249a01526e9e8c9ee330e3523340d4cda664b5f616cbc610f6c9b05a52d1c570ecf007f34fce2f7a921ce7f5cc3a38243393673f52bdb091741a03d3738fb8ee89bfa1156e60331d43cd9a5d73586f431aabb2a273c3f2335cd88e2d0f39d276ed00560a5507187800443b30bdda2b0e6b5ffef88b145ce627b6b8bc582702962b0a7b3ea566a19d57}
\pessHexLine{54bb684500d825abed125a98b22513999bcc68febed1c6cae38e51131579817ebd5805c6279fb8069ccc824994201b7ebb5156357ae155bda88d834b97c68d483c597687d206130cec08e76b0105f516181440cb35a3f91b04f62535f414e73bf50e4905812555730589b482fbe4326d3d9d1f5cbc20b71050ad3e921f6e811f5903184cea1ad21cb3b2323721db39e8c61b568b46882d9bd9159d7f78bc555b}
\pessHexLine{58ae3e6d61b96dfab2225de18ec2a783c70db2ef5a0b4c9afa060db41bce3cc13a6b909a3d647d0654321468ecf4321fd4d3a764afc7ca0da961fa7a3c1f7503171d8ab792039e8ffac3d0483a79bb1559da7d04883364bdad32bdef3ae4d622b684fe26db4455355b5a9fadd8b92c21f1838d78f9a46dc490d5f6fb0ad38b47c13e5a4b87caa84e33ecd7a311b9725f8023cdcc4de5e7f00be7842511542c2d}
\pessHexLine{b55bea4fa084edf5b8623f365cb90aa4783a6141748715ed75ac8146af67f66008c0a32d17337e0e54873db037fa867cdb136442b381dedde5aff7622ee7b6ef1a7e6509d09e82c61db036af2b5788eb43b292e53a8e76f8d8e9a1339ab3b900588da7d5dd860766ef470a8bb2b035063ea10b4a23a4f5385534673959750a9a7f66ebbe7f4d8a5a9521842050d5ea3d9b8743547f4f561dc26b721f50da869f}
\pessHexLine{d84e08a15c330347a16a4c9a1502b8e7cfb0e4729f403c064e676cc6c839d734f5188cf4e87bfb3cab1be9f5985c86230c0ae233f327319aeae9acd6e48014f0c5fc6fc2b5b36ec13375c3527f6426ee0a63b14b6d223a9c8c9ac2a11078bbc95aae1ad759e432b3e7e90b7727ea31e271bcb5f6d22de2ff5fcc7d2c6f07b5987498b19a02d836d2f401147e10811f4aad017943258492b4b48208ee26d603d8}
\pessHexLine{dadaebd1a66fd3e237c7bb7b8ee569abc2a8d7a0c3c404be1da41d6c5b3475a21e7a3864b5064bd01ab6781b68f955fe86517ccfdd702308e79dcbebb61d59e567cfc86bc62a0ba5a3bdbd97b607bfe04b860836d70b14714632506c247881778a07c6d3e4ddcf8d3299568dcca146f44cb9aa0eb7071b3cf9f2e7dfa4bf9b40c21d1717977ac841f06ef1e7b592251cdc71143d614b489d5e806e78672062ed}
\pessHexLine{4b03595d84ebb1eb5a903612dbb7d1e5d9e4747af4dbe5787a327b7b3689775fa04aaeb5456fee5f3b02fa47a80e1d4cbf9a65f6828897f1c2dd4a7b8f1d6053027b86ba332792c4bfcb18fa2617507d24f9f71fb23722719ca6505bf84ec84a785dcc0c64f01aa6ec1d24221b2f2eb41bfd07504b030414000000080000002100cf548c7648e5000059b502001e0000004d41494e5f524553554c54535f5645}
\pessHexLine{52494649434154494f4e2e6a736f6eacbd6b931c379225fa7d7f05ad3fdd6bd6cb8b6700d8fb89a2a86e6d93dd6c92dd3d76ef8cc9f0247354acaccdca92c4d93fbfe7446455e5235e45aa674c12998ef00800ee7e0ee070fceffff6ecd91ff671f7b1eefff03f9efde1c575bcfa72bbb97dfefe2e7ddedcde6eb6d77ff82345ae6abca6c06bfcfbd9fff54bddf1a767e6b9b6cfc51f9fc5dde7cefcf7787373}
\pessHexLine{55ff7b89bb5f37d7ca3ceff84bde7efebcd93faba9cbb125a782a83e15db54d0ce2a557cf1c234eb9b5029b6fcc767ef2a54ddd6ff7b50fb39ee3f5d6d1235db2e0a61bdb5354a57451201ad9caed90b19ab34f89b283b170eefbbcdf1eaa7cfdb7277556f7fc25bdc6cae6af9a9edb69f7fbadddeed72c533e598e8a79a7fae85bf0aaf7b81f8db06ade25dd9ec6ff1f7ff3ffe0e7ffbf6d5fbf747ddf47cff}
\pessHexLine{a96e77f5f34ff22709999bddf6a6feb6ffe3b3975711bf43c3f3fc69bbc9f58fcffe7eb7dd3fc73b5c97fff8f7ebe9a7a8dfe5293afe3e8f494f7dcc0f9bebcdbebe48f56a13af5ffd96ebededf31caf73bdba8a7b3cfcf778de7e17af6fdb76f7f9a744d1dfe515b757571b7efc4f78548a6973b5d97ff9a6071ff567ed75fc741b3fc35076df303079bbc37bc6dd979fd44ffaa9cff9fbbb172fdfbcfdf4a5}
\pessHexLine{97fbeeaec0f49f7f86cddded2a3ffae32e7efe3d1e7978d44fbb3ad8dbed37f5e2cbfb71799ee98a7ebaf90427f13b3df163dcd79ff0c3ae9f984f7ecf97dbebbcab78ee153dc97ebbfbb08b7421ffdaee7ebebd89b93edf550c5881fbf9f5feaf7e8aa5a0636e9fd42b7f80e3f98fde23fd5c77d7f50a5d7b7315bf3cbaa4d7db082dcfb437413e2b3563860c9ff48c7eaf7768cfa0ec3f6bde3f3bf8bbfff7}
\pessHexLine{99d4825efa0692e9aa3e2b77375778857d7d76b0fedb7fbffe4bafeed9a0eed90d5e125ae0fe0745f74f9c507850f4fcdfaf87f69beb8fcf1ec2cccbb8db7df9beb64ddeecc705ce3b779dd43007d7c9bedcee30407ced773596b56deeae31616ed7497ffff6bbbbcdd5ca477f8fc952eaebedc7b5e2d7b7f509a2b481db4feb1abcba2e37dbcdf5ca7e7cf55bcd77ecc675e26f0697539e26fd325e974dc1f4}
\pessHexLine{7c5ab377e85480962f2b5b71cac6a1bfde7f8a37f549cdfe768799b1aec5df769b8f1bfcfa34e9f7f420eb9abc057e7ab9bd59f9dd6f779bcf082a6feae7eddaae7af7e2cdfbed6ee50c817de54f68f104e95a3eec36f5fd3ee2cb3fae6d3778dbefe8366f9fd6e64758f5c7b5a377dfe830ee5fd5e81da6f2ea77dcc7cdf55a8379440bebe43f609aaf1fc9f310b7bad5f5eda65eaf56b259f9e07f5ce3c93f}
\pessHexLine{8fca9ec4fc17bbcdfed3e7badfe4a7c8fe6b53f69f961bbcdcecf2dd66ff7e4077abe5fba7dfae10dfd6c63889ee5b257d40372ff6fbfaf966ff84162feb6ebf699b898936d1667bbd0724bd7d5293dba7bcd5ab5fe2d5dd2400186ff3c355fcf804f1bf6cf2cf4f107fdd43c6aba7b4d86e6f9e20fe26ee7eae4ff9deb704c54f91df0179fdf68406ef627992fc7b3a70a0bfa734a971973f3da5c1f6ea9727}
\pessHexLine{f5d27a831b160d8e0c6f5da3abfa1b48e3b2ecf708e7fbb7034d5a961e08eab25c4f0276ebac6b909d076e230d56bff3208ee8bdaf6b85573adb7b60b7dadb1e1a7c5e358a7f058bf9a5beb8fe78556fd74a3f4dc1dde7badbe4f73d335e167fbbbdfa72bdfdbc59e36d7a1b1d5e69a5f061386f578af751bcade9f37708ca403a4fe998a1c9da7e2161dbdead79ec6111e2fde6bf563c76f5a41adef34f9318}
\pessHexLine{6e62216859f61fd71bae6bad167c82091f5aac7c6920bcf2224f3ef98097ff8c71b802369da1dd679220dd758ddcfbfdee2eefefd6097ff8b4abb79fb6134cfb20fc97fa65eee7d79b36fb016febeef3dd3e2ef5082de5ee96f8784eeafde77875458dab04df5ec5eb45a1f7f56a58ccb89d155dd3adff44b84c57f587f87973f56585e04c60ed17081f60fbb0f635351063b29c86cbc22fe30dbf6966168e89}
\pessHexLine{93c59415affdb84ef4dd66ff24f9555f7aba0c35e17d265a20c2ee567cf0f71bca4fa3c431e16988782abd8bbfae93faf3e6763fb5bc7022fceab798f7efebfeee6659f635a25dbf26b72cfa26defefc364e20fd13c9bf81a7f74b4e3793967222ff366e76b76bc476fb6b389275c3702f0db9d5c2ebace56dfc72b58d6b04f9a6931eea4c74d80358371dde6e7ed9eedf6d7fbd5d29baf2bb1ec0d2bab7185c}
\pessHexLine{f51ab95f39775608f6f6bbee65b91c747ddb7be375c2bbb26e248078606675dd5b0ca40b13fd76adecba9778cfaf2b71f765dd203f88afb4faf7b5aef9b84fdbdd5aa7f7fe6e77737577bb6ee27c88e9aaae145bd75f1f7698b5ab1de43fe355bf14be6e8cfbe83cff1afcecef80eec1da6fe7a55ea2373ffcba9d171a22c8bcccdf72bebb81c62ff36207c7362fd40ff4b4c8ab5dcf43de21a05d4fb39141f4}
\pessHexLine{1e4e2f41891fe2ee45417c98225bf7422b9ef3f26ebf6d6d56e43033e6071172af37b7f3baded47dc4cc898b4f82e05caf4362760be35ce825932b56494ec2f073c1055701c9fb98b44a68b14716a8f8bdd8bbbbebd9dfef57c616f5ad71b714e3dc5f96e25afda254ef8516a47a8ef83ec799affcd3765bfa1ded69913fc7abf601816a9ebe9e88be9b5a4b3a919ad179e02cdf6f6e6fe27e62a5f15870c5bb}
\pessHexLine{1d24efa7e47cd7ddaf5c114bdc2e8b11aa4e6d7d9d08beab1f61f6750e811ef69c0e8bf55773967d107d1577575f96a596bbe820897953d64b13503f417a19a63e480ec6bee03beea51728d0fd4ede026b3b117b1dbf4cad5b5d0a4feff75eca2e70d923d975fa0938e74dee48943becafae7fa957db9bf50d568d18dce9ec16feb12cbcd2559ddc6a39919cde6bb8145bd50b6bbcf5832826df2ac903ce5b63}
\pessHexLine{03ffda002631ad685a72581ae63aeba2508f5ce741f65f6bdccdfffa7248a89c0fe8145c61e914a3df5c7ed83a5ffc369652cb3cdabf77162f3edf5c6d1a53a3665ff1210b6e6a43fa446a7eaff554743bb706f128051b891f57480ee87c72a1f044f6009d57082e8fe1bde80f9b7a5556e8fed35ddcade89e45d6742ff8e3f5cd9ce77b14432cfd255ead78c3619f7609e23f4adfae98184b9b2627c2cb18fc}
\pessHexLine{5ef22d50e2ed4ab1a518f5200c8143dedf1ae1e9adc331c1274c2806b534bbb0f728398492f975dc73e9f900f028bd08c31e456fd74c987718853ab99f7b213a0b161f04efae5709ad533bb75f762a38970f702a09dfb45df3c4fbed8e35a2b368ef41ec6a93d7bce00df4eee0e757cda17be9757388e96e75b5e86ecd08dddddc6cd708f621ff768ddccd8ab7fbb041e85fd33f84ad0b3dd97b995ad686e131}
\pessHexLine{f157bbddec9cba6fc37dff8554b1cb068b98fa417af7797ec5ee5e7031a21ce40e1b144bf3fb5e9af9f34b41f0587619789f88f7ab072b06f228ada6efbfa7b758704e97adde6df72ba7cd51a37563f572fba9eeee5fec76bdfcea313ec8ffb0bddb6dea6e7d830ff8e6ab65f121eb7cb7e2cd5f6d3ed6ebdbfd64fac0a9f08af07d10fd21d2e3bfb9fb6d85e876f72b40e15fb7bbcfa046ffb5724c0fad96fc}
\pessHexLine{fb41fac752d7f4dbff647efccaf9dbcbae1df05ef8c7ebcd7ec34fac65658bf5c63aa0d6c3fefa5a71d0ea9fd73899417a61d3e554789d9d1dd8eb5a5f7be0b1eb6ce09094b52c38d0c6d5a67822fe0f0c695c333e43abd7b33bb4a7b2cb30ec5e9ce372b0f815d2dc7a5d179cdfde2558d7ca615f3f55d7fbed77ccf9af6511c59c89af9b1f03d65c832066f2d74ee4d6be27d1d621caaf0b7a6c505efdb2bd}
\pessHexLine{5ae97c7bf9d7b3cb20c7923399c997c2ebc7f944fc4dbcbd7d6293d5b6d5b75a5afd7b10ee41ecca497dbf7752568afedb9ae9b42ac9efa4c5c2323057ff563c6d48c65c0274efe2af4357ae5ab3589e0defea4d05ba58316f0692b8145107a9159f3b08ce266b0d22ef66d7f606992517f07ef3f11a0eb3df5b58f36e47e2f36b9a7d16e0dc91a45eaa77797367431ea556adeff493e4ed0e6a2776fcc7b35f}
\pessHexLine{8755bbfec8eb779bddfe53895f167e7e71f571db53b305b9ef364b8a2ee7cd8850bf9e7a8abe46a4fe1c4f8f548e88fc48cc7c7d3a2346c47804ef34228c08bdab7bd8d872579eefcf8e887c3843306322bbb3cdee239987c4bef353a853329787f2a6240734b328bae9577fcebcfe88e06cc73e6652bec8e7a72c46c50e67b716e5ce3dc59150ff91f475fbcdcc503e7edf08521f951bdb0118151cb2adfa7e}
\pessHexLine{5994bd8827475287ddef8793b997ebc633c2634e7e467c6c01f1527c38e81c37bb9562b39ee05c78d459cfc88f278ccc34385b9b9d90fc11c0f5b749c7742c79799c7742709de28b65a6113966889d67e35e8af55d7fc62bc6a578aa6a7bbb59eef5c701daee9625dfc4cd8ae78dedae8c4b8e6c6e8c0bbeafffebae4e07837bc93ec966715406b173507029f7704883692ff576a5f0ddc50aeeb4f05c143813}
\pessHexLine{e50eeecaa75e24ca4c8bae1baa7b69b2e6b3dd9219e1e16cfc3ae1755eede18ccb256fbf14ee576c9707f9354b39d1fe6e57c82d4ead5e6a9dcf7dbdfd758da3b9cf565ae372ef65973df9b1e44aff7cdce47f9e17b998171fd9d5986ef084673fa5ffce4b954c4bce80c00bc93503fdb71d8c0696f0374cf04f8b6ff190f9b9bd5deab17bd135ddd0b3f15582843717c92e97727fbf8bd7fbbbcf8b1671905b}
\pessHexLine{d755d47b48b65b163ccf4219975a35f7fa6ca943d5a5f5926b4cf2587e640171bec1ab6b2eb09e6d6b2e35b9cc269b6f71b9423d2fbf2e641cb75836bd63e99533e5a8c587bafbfcb43762358ea728d82d8251e6d0c5dde581be31c91df1c41a5bec91e32a412633aff4e3bd2c9dec0ab17563319a4a3d22d61fc9ec17ded7085e24914e08ae34dc4176c95bb1a0cbaa0ec79fe3da48cfc5d335be6270552f76}
\pessHexLine{bbf86549f07305635cf3a2fd71e45dbd8e8b62b77b9e5199eea161097bc6964796d02e7f1d4ecbbc9ef4dc276218dabbabfdbce4f9f2fea5440fb267a6e7b9d88f7f9b1704705b7eda653d814b9987f83d83d7cf446786672af77a4a66f91b28313b6f1ff716a704b6fc71c14a0e39a53354e84862484ff9b22cf8ea1ac1769aac1c4bfe36b38275d8283c3f28752cc1ddbed955b0238985d77f149c99d64752}
\pessHexLine{fd89df65b1cb03e9e372731cf348eced34bd38929a2769bde0eb98ead5a44202d15909b8874db99b5f21bd979965e507a1d96e3a915958323c919d9bd807c1795e7d10fafbdd343f7ebf615fcff7781f0017c0db501061de5c819d4a3d3b7877f2f3dd35ab6196d9a1fbd7e6ba6c7f7d196f6e987833db99c7a2f7a795d689fe52d7a89fc5bfc782fd945d21f7ae5ec51918762cca4daa35ef78b9ed3d29b89b}
\pessHexLine{76d72782e8c559df7e22fc6933bd9a7d106441d4ddfc18ce59c2203192367f2133a43dddae91990dc283e48a69328f6b069905bb1a841616b906a1c3c9f2d9ed9283248d7556629efb0e32f767a24f42f8d97adbc84f0f80f1f8b747dc70f95b5ff9f7c58f7f1a4f13bdfff572c4865feef73027d6b50721c6d6fd1d4bc1c673773a08f4399043cffe78cd92ec979abedb5cfff94bda6dca77acd7785d160546}
\pessHexLine{e9c7a9e40a91cbd48afbdfefd79a86c583310942fc91a585e39fcfb6e88f7f02182c7df9e24581d9cf60c982c3ef97f17810da6e99eddaa7bc9efadb939f871a72975fd2173e3e3fd233fc725f04baf74179ffb22f05bd28f61608eb66b73dc76de7b2db7ef56e5f678576f561c36d49eebe78c5d80c3e91fc3eeee38cc497ccc4b1cbfd9353b1efeb6dde6d6ea8adaf42769ed37e2a7dbfde34fb6e03aa19f3}
\pessHexLine{6567729bdfc682eba9d050287b5da70cb2cb8a07b9159fdb97ab197314c712fdd45eece7e5b7ba2f2015af663c606f1cdf6df6af3ea75a467dd8519ef5e1a5dec756e7c4f8fbc57ad741a83704e87b4fcf39f93bedf9b0a53d2df3dbfc332ea0c6f1afe33909c7124733f39c199d883d94a118f74107b1c1e75e24a85d8a4cbbbc13b109ef7d90b9f7e0a3eb73c782cc1b1a1cd2f8c8f742ef361f3fedcfb324}
\pessHexLine{8e0586975954362c0c4dcfc447a9b1e071f4f3740019135aec514acff727252e8a5e1e0476f5012a9cad313d08f4fbecf89b190701a957e5631dfde192249efd34efcc1ec4460a163e48b078cb66b2fdc3af2f3f9d6dc75f8abcdfd79b718921f36c6c95e441e67eace6e6d2a3d4e5daf7418485ffcb71bacda8fd0e83f2e26ebffd1cf7a3aa060978ab17708da330f148e63b98e5c75989297f7510d8fe36f7}
\pessHexLine{db0bd0a2eb322931fb8d43e89efcb92f727b3bf9f3cc880d02f7316ba107fa54d5ddec8bde8feca4c0bf2a9d511de987019dc48918d6fffaae96292339fc3e3baf86d5c07b63ff6ec4102e24a6e7f185e858099c71c9f1d07a2a36dacb6722e393e25468c188ce85cf8b498d0add622017c55e5d970fdb572313fe4c6c6507ffb0496727a7c68486d3474b5277574b833416084e25de6c7e3b2f58382205a71a}
\pessHexLine{3fd7fdf29b3fc6f115c33499593e21fb37ccb7abba42b02e75ddbbfa9f35afd03a2c2bae7dc75e7accea4fc5ce8fc38e899cdd66f0283269ed0760779ea1392a308d448e24d709ddcdbece45359a4781c38aedcbede67a42c3b0843323f0af4fdbcb839dc3cfbd03602c1c07c30fbf8fa2c9e1d723463aa9617ebd644466a6538f84d7494d40c54164409ee3d4ed51e27dfd1c11cef2ed8ccc38de1c768e468e}
\pessHexLine{b51dfd0afd6d3362b073f4f8e8b7f3b23ce7bff3e5a64df34c70aa2f7ab1cbdde4c7df1ee0fb8caaa11726e6dae1d7c39d1463edff54b770aebb4d9e91e1a98137dbcfe7177a0cbf0d336c2eca3f888c5be4f0f3e362c8c273967e1f5256f79b1110d11f951dd9ad197e1c1658478f6d1c0b107b8f6dd5f432f7eb2aab58f18a459841e490813f6597072100f8cdd413b8c338161c865f87d5df61136a748806}
\pessHexLine{b15e00207cf673460b76f7bfbfbe2fd434fd2547372bf44a2e049808bdb0def986867371ffc7d94ffdaae6e5ef872488ed6f9303fc90fd3070fe05b103dbbbbcf9a3171aba7d58c49d9ed5c75233506810bb5f8a1d8b1a2712936f7e2f75b4b43a23b3f4dac744f57646667cda3dfe3e41460e0227bc654a8a77ec7c881fc7579f06913fc7123f8f61dfe1e7fe24c3d4fac1bdc87429c623b1c154c62ad85e08}
\pessHexLine{8d2e479f089cefee5d48ac7b9ba5fe9bb982e5426a6a97e758669dbe8b2b598e24eeef26999fca9337981cc9f493e24fd39a1ef0e2a4591d24e6e6f141649cb81e4486027eb55d4d3084234f0d2fb53418f772b36fd5cb8c2f131f492ca9faffea6e3bf7de870a18b53ce08d4b9961a0faddc209df7e2c32fdebc3eaeaf8780d522faf3637376321f1fef7f1cb948e45fe765361c165fe5ddf6db7fbc91fa7f7}
\pessHexLine{081e04fa3933632b0739fc63e6d7ff7517e187b7dbc94f39e4555efcdc2f68b204dfc7a985bb9ed39d1f2b3dfd6574181e7e3daf017dfaebfb4d1d59707c7b7fe5f16d3fca1789ebc35dbf4306fcc9def7e8ab3c0a2efcfccffec0f4acd054d1a713a1a3fdf05999c935c763a1d1ab0d4fa46e6e76dbdf369f6769c441b6df085b78b5a38bf1fad3a3d7633bb90fb23ddab84cd31b119a02e607a98b9a58273f}
\pessHexLine{fe36a4e52d7cde810e4d9cff3f969c840287df0fd170ee9d1e6e82bdefaf0541beceec0367afefba14fcfb0f1fe605de7f3aab4e7a22323886392c7c2a7918c505a9a1df16841666c252dc3f131b0ffc07a121cf7471e2f40061c2d1df8b8c571f3816991991fbca314c28994eb539135e7ced7e8417cc79e89f2521c2b037e371fb207200c6135c876b5d478594279744283724488dfe54cb40f2a73711dff5}
\pessHexLine{3d33649b5cd5df467effb5779bd32ff0ebcb4f18c7bc1fbd3ef041e6111e8cc683539199073de0a11999c9cb0c4f05a6d10444466a469dfd3481aa1e0526e6ffa3c01c667a949af98e999f38695e6f7f1d4f1c39fc3e91c5f6b09f3a72466b1018aa2b4d43d3c1211deef6b8ec8101b64f80e8a5bc807bccbf21bb9cf8757c541f57ba98193eb6dd321463f96eb37fcca71acd2619e4fe52674d73109a693fdb}
\pessHexLine{18b63a6a28fce1789bfa5260df23bdfd97812e4ff5f2bdd4d87509a71253ebc60f0293f9490f126f6bbd9a1798587d7e1078d885bd9c4df7d7f04c24ca9cfe3ccd0c1ee52686e441e0e0c01705e852eff675516ec53b4d6c1f0cd763cfafad3fcab09ec0eda791fdb64791a96f3fcdc299f01ba742eb1e35d597a752efdfbf3897c0e3b7edf9b41d0cbf8fefe00ebf8d5c097fcf00ae3ef6493cdb6b2ee11fd2}
\pessHexLine{46fb7302630c63bc512f590b1aeffb1b399f7f176f4f3de5da76bf8bf687ab41f077a021080ce5db9e325212eae90fb9480d5ff988ef37bbfd97e72344f649ed4733c2563e81fbf96faf1065ce79c5d7b47f7e7167ebcaa7f09fac40fd154dff7e977847f5e6f3458ad2ca07bcaba3255a57b71ef1792bdbbeff35de7c45b37f6d76f55b868c2ee979bffb04f1b3f27e4f7cc4c3fcffca2f397bccb7bc4cbf17}
\pessHexLine{70c16c9ff2880763fccfbbebfc95d361fc41cf5fb2b0dad555fc7d9f3a12999efe402ee09e1ff17aca53fe765d7fb78e7b78d66585aeaf7acc9bbbabfde6ebbdebe9c3bec5d24f9ff4fe2e0d1ff8d58ffa064379fa788f2c118c37a096376872f57c74337d75a3e72fca7f9e17a57972e3a78cd7d86326aed15e7ac008c9986e72fb7c2a0960a1cdc161f64ce0777ac6e8b99ba73ca2df15d96f775fdb7e2c05}
\pessHexLine{f449edd787c4f107f448e2fe7694af7dc86872d3dc039eda6dbd9aa7367abfe11a4fff8130ebfdf99ed16cd355a1fd51f66ba652dfae67064f6af1e45e60a3a74eb3bed113a7c65fea1ad7fe54e47a2abfde499eb5237f7bf2db3da1afcf1a3ec12ccf5a3ec194ce5a9eaf559d34daf55d80fecbf99056fffcd52f73ef37d2e02f9beb2729b88f456fb7334064a4ddfb4f6769bba30d1e52e89ef731e809f297}
\pessHexLine{c9cdab1af4eb7ef13cd96ba1e93fe3d5dd0af9c19f2ecfb7fb06dfd79bfda761042f2a7ace35f8ed66f9d9f4000beb1d27a2ebbabf17bdffbebf9ee5144db75836a47171928fedf5accb9b6ab806584cb4fd7e133f6eaf9fae730dec3a693a52527f5178d1778e36fada577b3eb2c63fda682005cf47961257883f1f3dc3faa486abbb65f20113e5029ef690d55367f209ab9dc7d9135849245dacf0af69397a}
\pessHexLine{cbdb7cc3b459ddd1ebdded9bb8bba88b312eb8ca551ddcfd9384d7fba94540752fd8ef42af74c483ec63ded9ca066fd7f4ee877a7dbb62560d622bdff7203c7acfea5c8337751fcb598ee8a8fcc10b2db1f871f1d52e61bcd9106cbfb6f132839f78c0b0d5f075ad9ebfd994b20213cd3586198263fdf695cfb82c29f7e4c6dff602efef5afbc6c6dff60217a77fd6b47d125a396bfbbac6f6d4368b4472aadd}
\pessHexLine{6aff38d5707d849c7cc2d222c0e203dec4bcdb3eb9fd9abd96e5a6cf2ff76d9ffa84af1e847730afeb6f6cf9f58e6dac2cff683bee118ddcc77124cb9bfb267e7a20d2b7cfdfbcf8c7f3e1f83f3aed4f9b725dbfc0487fb8dadc7c5ddba16cd9e67672fc57b77f3e5e4ce3ab1e35b76db9fe294ba3bae2495773336ba1fdec9ec942dbfbaaa7ad9d5df8bcfe117db5beaf9f18dfd879731bf06b9a7ed3a41e9e}
\pessHexLine{f00d936878c057f5fe9fdfbd7f4884f89117097dc504ea9fd157aff8ba4974d47e7e4b72c503be761ef0111787fb9ed2eef965fd8e27355f8a28cb4ff8e64f7f7e5e7de6498d799ee0ab87ffab9dd7d0f822a7e75ba6f2dce3bead931f1ffc4ddfdbef02cf6f4bcf357ff8986f99722c48ff2dedef37b3bfa1698f54bea5fdd778dc93077ccb647857f3dd6e4730767162f9294fb8edb772be16ca9c3ee66bfb}
\pessHexLine{e3f109df32231e9ff2956ee8e29cd9ca76d395d5563ce0c387bf7c55dce8db8d9f835ad9fa6b468bedbeca47f70db760ab2fe6f8f15c6bdea6d3ae4e8f673cb1e9f3915bb1573ee25b5a7e9d8db3edfbbbb4e78990afebb17f5ce7cbc4e9956dff8d4b82e7e5e69ed0f6fd3e7e5cfbc97d96146c6f38bcc8edc7bbcf6003fbfac04cee3790faa7fe6e0fddcd24ca3cf96943347d7b77fba96c7fbdfe9d9e7abf}
\pessHexLine{40fd7b75e45069e377ecc4e10cd7533cc2f2237fcfd7e3b39e1a54d63d75c590fcfd870fcfc74e0e2d4b3fc569b0dd9bb8ff543fc7995c85e9064ccf7b572fca26ac6bdb27038d14689f6e3dbb74362a7b9fd236bba23bde72a41cc4da36dfaef5f937347de2f81f5a7f85c2272a5aca163a13bf3c02bb247b58819f5f1e1e6ff915037668f9baf6f5e3bf46e95768fbeb96295d5fd170b8d2ef2bda7dcda01d}
\pessHexLine{f18b27367bd2847a68f504433d6db31a8f8e34fd8acefc103757f313e51ffbcd555fddfe81672fa4a5f70d1ef39416a9c4207f79ccf85ce40730ec49bc7c2471b0b9b9bcbc09e9e797657157343abf4e68b2c9425c3a16eecfa42ce6c7f42de0f9eef7f9d675351bf455f1e6b6054724ef57b58f20c45734ee93e6bfea09fd8af8f39965e5e94633098c7da3c315458fe7e8fef0df9e3dfb8f3fe21f7fb8fd14}
\pessHexLine{95edfef03f9efd6ffc097f7e711dafbe60d8ff9f9ee57e5f794e7bff9ce53e20f3872e74c6356355d0d52499832d52cb9c65162eeadca4a9b986984dd1219a2ec56a5b8c26745d276b51f20f7f3cd772b8cdfec5d515e82670c9832a118df55d7551a9944aaccac4964557730e4ac89665e7ab10c5a9908371493aada26f05ffd2aa541997550d47841f144a29f069a614176a962d7a5f6a91d56563f01e25e4}
\pessHexLine{6cad54bad54eb5d8f9128a32da47d1195bbd966159e1610100139efcf441713325b9aef92eeb2a5db6780bd7a9ce18e94cf6bae9860f2a3108d3bc3521faaeab416a9badb4d6d7558a59e47b77fba052156b4390b2d3bab9ce556d3bdb79e54bf3151fdf357c4fa9a1cb2d669d5cc95a688151ef7232b124b5acf2fbb7dfdd6dae1e3fd2db60541772576d50f84487c7c9ea3bfc656ed0205db45d6dd5e9eca1}
\pessHexLine{237751f8964d2a5df64537b342637fc7caebedc7c78e6d0e93a7396b241e128ce88af6aeb50805c6686b34465b155322f437998a36ca48f44a1459562dd7e8bc465cbad7573a4c06ddbace63dea3ffb4d398a52ac45ab2c0e076c994ea94c8a149cc57c18f3559603a27a7aa8d2bf50de7991f7b36a6843e34c645e1a0a7841a7c8946c01c61284ae55a53a95d88ad3421a2cf35a7e072c60c0fa15ba1f5d575}
\pessHexLine{b9e9336cee55c6807181592469bd2d0613c60889be4bca8a8af91284b23517e7834447972030965ee8e06a56d966bd42e5fdb9eec7cfccd9d9e04dd345350133d429e904f3804fb231a658306e5a67978acf98305a4638074c65513bf44359d6795f88e7486512c19a948b903e66e5a30bc58b12acc7bbc0254529bdf4099ec8d5a645e78411dab343145e22ad57f95043f1517769b6932604d3d5284ca1e733}
\pessHexLine{c15a871f8c543299904bea42f3f8cc0847a8a4b2e86bd35a30313de173efcbad3c8eae3351359fa22cf0f2f0ee51c8da61bc75d4780b8169de62d1e867f47ff05a3bbca733e88990a5137985eaa32b3dfb9cf5a3cf2e46c1326354f872e344952ad3f3ead2a432f05005b316ee30a56a6be9ba98e039b56859c71cb358adfb6f7770880f6a43b61cd4ce23a2795f7d94c143359c5fc01757cca2da5aaa1e6100}
\pessHexLine{a6e5e92ed139b2159b95eaec8a4fbebf81ec41a56ead55e164d4c6d462748547ae5d91b65ad52cfa00df5c43335ee4ac4d86a72e194684ff307c2bb55e655fd6ef412f86ac24633b5850c0e809d5290b57a5b5b4cdd5245442df7aa9b3c5df87aea88ad9949c951a01d196153dfc36ee3fbddcde3c4ea8ae0ac433676ab3111140276b544c4e0457d0a3d9b5ec4d1405f3c727e730a4014a73e9c38541ac5da1}
\pessHexLine{12e01f0871a891fc38914587b90c9bec72ece02315429d879b0aae1322198f9994832c0136dee025bd33c509cdaf069c10dd0afb7df7e20d0b933c6208383af807af1939817c445429c3ed2a6893ae0b354527bc14e85d0c7b10b1ea52604d417ae37558e118811cf227a87d1ccf1a9c84bf056048082201dd9b30a36cd051c08881d11c824bd378a71a10ebd0af26c0877a442ad7ac5ba9b216d67be75a1a17}
\pessHexLine{bc1ecc5501a3d826143064e71422b6d0d1c25473f674563276b9934965014702c7a1117a856d5e222c77ceaefade0c705b0fd5131f3b1a1d9a0dbc5e0bcd5657a0b87a7c26220dbe18614dd181f8d89556f1d9499ba8e194f1a219b1a0b8f58a0fe5321e837c023c542e21f299e432a70bfa1a030ca05660bc8871084ad52352f9dc542888cade594ceb929aeeec7acdf794e20111e71a237caf4d1ab31698b7}
\pessHexLine{3a58b06d452b111bdc7112a62ae111101172aded0420a2c1ab64e1d1e9eac99adff527da1ed4e3a335f0937700a870cb98d4c57508ae31369b9d5488f02d37284267a8e6101ca4b71a212afa509d5ca37e1f37d74701b8530596943b3c45347c6301f8a4bf6dc2469310d8035c44ac9d2d2e45610189056664d7838428dd8abe7e7f973e6f6e6f8f810620a0f5802c9d0af48d22006e80ddc05b751db05d020c}
\pessHexLine{c800a95d04fa061486cf4404022c10a12170d9150e92972b9cb80d50960a2c2c83418c5170fc982ed969abe0186d0b084b0256a475002512c06f08773661de63b4d1f56a8519b132d4cf7de9a5a108e4836a7877f49516d08db0d6a254883ed14504da967cf402b01d011120474b4cc0e438da306c07b48579e856a9bebe65adafc7681b3b05470fcf2b940c3280828862aca31feebcef40832a8095d6e88aae}
\pessHexLine{81d3014d29181cc057f3f8c31a9d9bc74f840b3602f145001e62107df2f03f888011880a4f36e8f18ad08698ef8aa93aa0c335f95816302478cb65754321a10785568b62413624ec130116781ba14f489066e80cc0a9c9f90ad6a76ae7005e80afd01d887ef87e2552b89cb644fc50c7b326f1fa7115e491e8e4287db605d3b1b8020207450a90bc35f228c4248c38a87a8bf83960ea8298c3ca451f8dadf0ab}
\pessHexLine{150e6b0e8f4802d667098210cc9a36a11a4c25c46ed8890b0ea40a1e09aea26a0fe298032751b108feb05284c430aff590c37aa8f1f8089ba284a944436f6f6c0aa5009854f06684969ce098d197e095b01af8e45c018f45459000b47008eb235e684ce95046fc31ca55fa9e06fb84cb254b0416a6b7e924bc03226e0e704ff82e047d3065d807869f8b210db11fe46449e76335bc4795807c228063699193c2}
\pessHexLine{60c2349dcf25e610e1f9bd9008a841450bf78b49866804ea1510039a866f6a212ea93c941a7db1dfd7cf37fb23c62311a19d76b00fd5550dc2d5a526bc360069f8ea0003151e60dfa860337e01a98b35624022e680ed56aa7d38bdf2a0d8455daba842b58ccf06c3f19dc17c065b07170811f43669596848305e4c5cfc443c8a8f1504ab72ade261dff7b19f5d4b9de2cc9541a32311c0a371966b3bd0dd2959}
\pessHexLine{8b0fe87d0338ee0d7c60b5329bd8a44e213b20d8d57a6f8fd8b3295cd1c9601488e37047c01180c10068de741e2c003014a80698062f07f00da4112db84d91d26168db4a9d878b3a8e96d4645018b904d52134599400bd02098860519a715c816a58903fa72c7980d4c48f0e0cbe61bc8dc92b15b382fee344061e08060815c01e21039abd813b06f7a1d32f647760065e81d13686406923bc99ee34fac5a1a3}
\pessHexLine{57eafccb263ffa5fe59306350ee8653a01509c4c7e0aaa9835a615ccc4d44e00b7148d5104683032090d572cbb00aaa756ea7c8dbfdb1d313a20bf1201c74c2998c4984c416b83480662e53bb0c5d414f122be144e2956991dbe1f73ca808d00b0ae351e5e39f3184ae160b54888a4b00f9823e2b2e10a137c2d7068349d05f14040c0e71ba12249a7ede8b15a48d184b452e79bb8fbf9c80977d5194032442f}
\pessHexLine{c04083c951028ca7abca82432989100ea00dd8d4716e15ae6216b88dd6415800d1ac9d4843898c07cf2f11acf01c07ea2f94d159564cd52c84300dbe59c25f586713a0aecc003070855c93a08ff2805271eda71e4e443d3a26d9c1edd2e5c30ee08543c6cc8553280e8134458d906b001781fb15a20c620d5c4911597be53b97d73ae2feb69147a82d24fc3ad89452a5858010207329b5abe05608e6a60afc4d}
\pessHexLine{55ae75708708e408093a87ca2f2f2aaffed4fbcac88f60b0d21481f8b257b13a2e9416f877ad19e4486d3b0b4c8fc02610f9a0a870cddf45bc89c58038bd566f5fd5f188cb014380ce802b21ca38b028309708eb879d745c0168456821acf288f922484019611448ad2298936bed66a838fc08d2720235c303e1fa80f4221f07f794c1a78d2f08f5566116d90a7896615afd9646883e8620752ed5acd47a0625}
\pessHexLine{4c4906ff0747dc2170a99e19c2cd9a087285702f9506bc075fc5df67c4a216e0a512808d4240c05bda25adfdeddce508523cf67246f0f09d0d88319133a67429c16c1cd0318804d011e894c60c33188e00178218877f760a2f0968e397355fd5df36fbc7d51730dfd0af0e00f471f302cf032c6d5d00fae3528f6c5cc8f25610b3046070981a60692d0a400b20725e617fd5c0e1f8c0d17244a7e1d4a3151ae0}
\pessHexLine{3a2b388c08809b7dbf80679df3d106503bc473b8851255439003de007175d5b932af72281eff3881b8e40290cb2d86148058a422ec431ce1aa7f91c2574b9a1164abba824da95413b177b3884bd2cd2b1b4a359fe206a785c9dc9d81bfeb9989d1c91668062475caeb04a2ad80520c74811074157f6fac4c2501fafabc46e1e5ba7b46f8c2037b9ce7318900c3307165321a2e37fb8c280a520e48a34d8d184f}
\pessHexLine{0cb422ebd041ca22977cd149c9eac7a993102393d2a08031600209f4a2cb4ec902c7d369013ee3ad4384c177050c6987b954115e5305d1ab2daed1399ce37e18cc8acf123011004dcc7650b450c91b84c2d707e0ea124137ac86e5807607d101ac816528607e6e4686351a4fd993aa492ba020cc40ccc4e6c14f013e9281c909ae9002930904cc167d451fc81603bed11aa0c10e7ea98a798df78bfbe7f409f8}
\pessHexLine{323b0409e0d99a4ae96c822574ba816f980c2c2a4126001d122201682b3ca1b54d649b80bb0dbf7e95d6cfc77e07a803111f339efb974e65016a5895b29857c0cf80102e424034c1d533b0fc0e610d914522ba739163018c0d79514349f247955d6d4e6bf8b50c7ca4ba0060090844c700cf1de0da8a69c0b898436076c045094e3ec1e3d7800f5d9a3e17d72b3c1a28fd7444389170ab2a26e1315b9b42846e}
\pessHexLine{11df052022facdaa6439a93bab720189a9199e841f5d17f41edf53f018b2617a8aa8d6703fae72bb56768c29ce7bd80f34773122b0407fc80164c7050dd0e205a87102879ad7f9767bf5e57afb797384727dd4cac0c9e6123839b383d3b6802488695d4b84d00a8450a46825a249c7855e0d78d66156c3432d61bf1e071d92dd1ebc814c20a40af6981c061246d945cc542e7670f901c42c34781d742f02b471}
\pessHexLine{a2540d99168853525ac2b8bdc68303ba3dda9da96097de39092466a4432c541536698be81a57ef0bbe4c1be511bde000e1f282d5a02f200096446685ce7e5dac1d23123ca0c1b146099be0960bbe2f55c9ad17c468bc4be9c0a6008e02081add5d2c02d61980603418f262cff25a84b1698b596fc11b5442f408190e46562830982306710431551a10140bd7087098c170b26ab236ad084d30abd7e83d9bb516}
\pessHexLine{280790ba01b2e253b98c035c52648509823009c705dd040412b4ea4095d1035d172cc823ba1d907ec1dd1eb2ff8fb6ab01d4e1878ab2ba6b9d53cd8210945cf1705f7cac59d75643a8b283a3c2082489405bad4fa121529b256d430addfbcd7f3d7e2008679212ac0e7823231837ae5d9454b8400520cf7faa5c19378381b7b3c03b858b8f2a6bede093e6555e2c8a71ad00f4bd0229baac126d0e082f861a40}
\pessHexLine{d330a3bc325ca32f1d508156502d23f034e29d85bb480bb87d18bb3f9d6c06942a1830aa17ce4b2165ca80e7357705f40c70a4034b02c0163975966b54800ab05d9244055fd1c905a435b22a1f995f04d3d245234c61f4141cbaeb60065593cb735b221b8d895310c11052002e31951bac2422902c7ce2e15292c7a54d7819aece5678e52a9ab35dc2fcf31194011fcd001569ea205c20bd06a4209a6614c6cf}
\pessHexLine{4abc9aee5669bbc45afd8a01e67fc1c401d853e039952119866710b5018b3af4b65226f896a2cc41d2e1610a67a664d5b84aede9403ae93aee75720b1ad1098153c2a19b603967021c80e40223bdabae35014602efca0a475e1d31da8273edcf5ae5936f2496099d0199e5b256e712f917480108336c5f741dbc5d53e87d8c5a30162cbb6a07e899bbecd8d1170a0f1b747f86d15f6daeeb595617f3263a59b9}
\pessHexLine{0959951491911251012690a38691c804c0085d0d3c2120644316900856216a0773d54beafa1a0a0fec0e16a50450932902df06aad59358814f8a98c0a2e05f06e1b9549980f49cafb58391760d91254ba596943d5c9afab8f28f1907d49f9949a5b9bf21a1d222f2c1ce938ef079ce0574afb60de40bf011d4c7834b175862ae23e1ff4ce3874fbb7afb697b94c81599df047e8e692a43409847c02b820e883b}
\pessHexLine{533447844378b87e79bea10b014c3a046c180d34da30a5f12ff5913a2aa68739a017c05030252e7f82359186780c9b43c0725c8f864749403700ab880932c26e1c66912c9383c6eb6d1f9d264266cafda631202e222ab43aa195037b04698b010ec4f80a8b2b9dee17a24308e0b300915caf6d534a8ef25a1ffd0983a8aea080186a387b85de073c55d1219e5658386cbaab20a8353057028e2ed3feab24e868}
\pessHexLine{76f2830824ee6eb9ab77b4ae2118b0730034d3019cdf8027651a10f805434b8437044eb321613c22c8315eae36801a7af4ae9b52d51f4662079e686342035c2542986b95c30b421864c1c735f41d281c88862c05901f6e5b37780f665992c25a90382367b5bdbd8a8f5d080e686c4598e3aaadea0a17b211ebf06960f91256c7fc4d9023013818115e3d987fce8589a9c1c911dc79ace9a11edb51842b20669d}
\pessHexLine{0ddc0a0576877b00e9040cb2b93aaf152c19f12c239a4ac39c2042708f2824abcfad856a27f55dd8b0f3ca739900e608e7e0a9c0010c08a6a30287280d8bf6164e2b83a2a22f6dd68e69ae5cbbf0d194294dffdcdc6ed255fd217ede5c1d2dcb048416f40f00325e3c71a9948b3cf07c6406c14bd3025c115dbe87d384cf02ef8ccd021eba0c8359d076b6de550103a25222f926119bb5e4fca8a1702d189e03}
\pessHexLine{01ce56ab8548ade077b82bce13c7af74a087e2b217fffeeec5cb370f1bb043c99a63d7019e8c7907b8589a0be4f0fc8f98e176411baad4e040a1932e019680d2034a800856a335f769d1cb7a95c23ec9fb61614de3b980ca0e242b5b6e9400f7a10713803a3e141c44b7a4c18530ff938b4623b825600b955597735bf8c497f18693e52caa818d64cb6d30dda4cb121c2433fba026b0316096e61bbed322b805}
\pessHexLine{92d18280db899ae1c702d7c346927ec674f617351db16a74205367983b86c008fe25bd8e5c09cfc0c9ad26cf4c31046f8b7103c8cc06a661739339d9a68c5ad0f9901bfddde6681fb4c2b03cd4c15197568856413c6801c502cbd2fbd8280213acc80c04982d06405bcde4480db4b656e9f114f2303b3d2404164e0fb89bc67453e10ae0088020f06776f897e74e0077da3d62840587e840ce945fab9334e508}
\pessHexLine{c423b639900618620b119f1c100364cb1e9f4982a46d873e86128c228c47e12fbcef4db4624201c2ad55fb7e1f8f33d610be35f34623334a40d9ab122e6314f96f40c190841655712551c1f181a5d484a9243cc216ac6c41ebf71b2a3dddc7819b360850dce4c58b17e581f2988a6d990d08300a64a941f50b286913cc27161203191cc2934217a5551a4f3771e03c01b5b8ba634dc693353c122610dc7ac508}
\pessHexLine{67694a04ae07564328930d642582e946057f07d6d6d58511fd7e177f3dc2d380b488ae5567d8772b4c9201a070d02dad0b951317931a7f93e1e2998108ef8e1ed0b9ab01907059d59f37b7fbe32c47d2040c627408b851236c80577333a68b4cd915898bcd881d80522068c684c275792e4073a70813685ee3abdf78e56adddfdd1ca543180504d930590125802f2d1300ba8a67a1d384046177d2a0bfb5d400}
\pessHexLine{654c1912896ba70450c62f4c99d7fd55ee77c73b17005b99eb3fc60dabdcb29a205a74cc0e4e0ed1deda52bad81253d0c0ae31d8b457ebba2ee925c378136f7f7e1b8f768f3be0718fc743ad2bc05118d050bdf160e6019ccb671821b0288217301668a04b4e912155596a5479415d7f691c13be6f4e30806020ace0390e9e12113fa9c6216bc902955a0ca60f9afcbac1180c1829e8094c1091c675dc4369f3}
\pessHexLine{4a7984ebe8f0076290adf4d6a171a40222a60395e39297e9985008c373c25547b6a4a580b743d4d2d681e5c3ea9774f5b71f9eeddd12f8e6223b11052cba601c23a22e9c9de2c2a8ca25022a726d5bba2813a80337fea2b701ee15b2eb54eeeae324c58ceb3aad497ab80a0184d6121041047a9759834b461ec5c04456c2f448af3903f6db3ac3c9b614950f1a4f7000009c4f5ad6806e4a8052d2e27311bc14}
\pessHexLine{7cb495184b2637e06b23003d98aeb21994dd100800feb56eb15bbf5c6de3310d1309d8d6a9d4efb944cc09c403580260068c91db6c5c28848b9574ecbeb98ab806c81d3382715efa3e8ede09d0cf880c2e819c60a6c656520d30452e86448c58c70c4d0423700881ce74f0754439f0a6113d5ce0e3bb257d4371cc1357ca790d540337e98a418f5ac04883b0ac5d05d580ad235ea0034da9847852200ada0247}
\pessHexLine{080690308596260d4fcebddbfe7a9453ccd5d70eb3c5a68e168e89084c0ebb94065e5558d96f41e5003e1f48a2a1996795aa025c8852ca15fa4e260c5cb180b981b9707d32339180e718300df13536f0c4430596c2d46c307ff8f210640665548e785c87057d0f4bf7279d0a3ac17566873101610a84c8d2c3d1699eea1300c552aaac092f3d788707f0a8a0894628505fe083854e1df8e8a32b858fee18c635}
\pessHexLine{b07d06a91746e2fd61e5dcc79459c23a898a6541f4d2115819e006a4ad035e85d1a42565bfd2793f62459d1824406c058027d853e1de1937d98147e16e04f7dd013a2af00d6633381a406327a3c0008285e4056d3d5a3b19c0983a38eb8280a161c651673a9456113d30352c6c12deb4348f08c954500048e111513069e066b989b9a430df97a87d9c325570d34e687c8f00ee2fe00ff84ea045d3e5c44c9f58}
\pessHexLine{25bace1410010b62692ce258aa08cc81db18cb1a77e5c4ec614d3079a0a40a208a485b0422a0e3ce5107301ce0c23993102540b604a26e9530d9c0cd5fcf7da6baa49050a69e5a45221105f965d26f43908a06aa8ac6cccf2e37e0a8c0b30c5c46000621c6777dceb485eda043cabcc621f504d1f7281c06c14d9e9025e22ede9d7bac81e99eb120de0195c5aee40aa52a022522206909ab04cb8157c2ffe41a}
\pessHexLine{85277d4ab752b98c2c0065541f5f81e2ade641aa0c1ee9f0ad1e0ccfc0423a477dbed270347311cd12917acf6953e2eecb896f438c003573557b89985140340c0cad49840f0c96ed37bf6d36088da273707ec0729e075f2ddc1b975856ea3c058a809a303c70268958a141d302982ff3bd014004f04d468c0237adf87c8930d2958e4904986bda805f79bda4f4287f34259e581225680659e92d57758502f3d4}
\pessHexLine{9ec4026e06d810f02900dc31e71181130c19984a11fe2f18c6fb4fdbdd198b713cb7a341d1106b72369a5bceb55a1f9a074d511e93b3c019a5e42111c0054a33c917380363f0a54b0aef76375777b7279e5bd8967c629e751b52dd428f9640c7a26370067b047401a1c83d3417b90b066003fec16ae6e7cd6becafdc3d5e80c5a8a39b226160964c84b7914966983ace660f9fe07250c014e0de2272f59587b7}
\pessHexLine{00d1010aaa5da1ebc4248206b70e08114c9307ed96ccfa974d0b6ef570e793d802541c8e1b68104c82e7320026a503f0d062c1937ed8210a9ed3268dd9d643194c11627c07ff011a034ec4654ac4268424bc05570182973c7bed011535cf25a083eb82d9ff335ef5e7394f5d1b423b70208fa5051e780079b1c51905d726049e2a94d4e850090cd9a50c2e11f079c0bf5deaa457610143f52b6f27bd6a04d019}
\pessHexLine{0c0074147830a94edb68724b084c3e0b5a3e1c5a869528d798cca9817c25ff0dff83ff4d900a4ecae18eeda36d24ee4a759de1fa8c72dc69954a1a1031ef6b9fefd4194c46c7c5198b714e983306410386113520784ad3aa5ec2ea3efcba7dd414556522556e3ac2c1649ed5075e820182aff3184bf24c6d0180c194cc9afb86881fa09d4c2340b89fd6342c1d3c4e1080e70637019004b2e4117a430dd923d8}
\pessHexLine{851c2af7ff33f003a6a1f15a00b99580a0c47530009d2e3837ade86f39dfdda0038f8fdc025f273056ccb31e0c35582e7c4672c6c5642b5061e3e666004baa6083f03088c54085ece1e4cab4ae035339c22c18f4e041bde09172324c7dc3d4c2a729eeac025627ce7560a6c0e98069c88544a52c228514ba9bd6d43bc9478bc63820520703c611415404fa26311e0400065a9c809b4624d20081a51ae650c1f6}
\pessHexLine{10eb6bd51a31615ccfab5d9fbe70541bfd61ddd76b43e80e270572dc61da33770a54dac65635c29a0595b68cb75d4c9870f82e9b7312aee72c6a62b41eb668cfd65f15901c14323b5355cded1c2006d91105c131f37836cc8c27de0bfec7b36b0104cc033e23c0ba1ac4b8b61fe2ee45893727c92fc53312db0e5ea781da8944cf184d2ccccff44010c006500d9fc5820a40d2b5cbe83fdf001a60147e52d3d9}
\pessHexLine{17c141147c125196b6427a306655a4e52c436001c2ed246c8df5141273a4aae5cc448783cb327769fa8b5edeedb7ad1d5102050bd6155d85c941d8cc6d22601d8c922b085baeeb84e15eb7626191049f982b5759e1b4e061a6bfe7e0df4f1ca0f32130e4f30b32a28b8dccb86ad9286d5c09c50281704940e3136a4bb5c01ff3cc77301da6cbd46487b2d79ba3bccccef3d89f26692c70041e883b368fe0a8b8}
\pessHexLine{768abfd3a055f0eaad01a72aa02e9e558a068cc3c123993aa9e5fece96936f823bb29a7b671e680d4822a1ab8ccbaa83df4d2ec0aa749fb9db4ceb34e029860d6e4c121ba86c7298d376bc1a6d11a940778dc94a74a0a61aa3cd54ab085c83d8ac60463063ceb1ea3a996dc06489b175165c48073ba9e6e2207ce64164111297635b6bc1891c42d2962b7bbacf7a0f1d17f68c35183bdb2aa64663130c166855}
\pessHexLine{5cd4f4f253cdc787f3008630ed02738d1d261f9c0f70bf8563c89d87e756d9e31b1de00d90b0e369eec2b8ec404b3b35b54c73a4ee6493b981c7831df2542e8020e8be5004520acc26e3ef788e2d57b038a6b58172944c348a2006a0c08419b9a8ed147113d4f0a894f5ad43a4ed0ad08ae2a92186e0a48b645a34586b8dae0338b51e36ceedd4c803eae08b93eaee17688eb647996750411d2abe08f80d0c2a}
\pessHexLine{b007f1b720504ae34b2be64ced8f80a373ab852db26c8283dd9b6e51d3c9a487230515022292dc71353c548de0c548d2626159932cad09b6b2380ef3849898978a017a2be089c94c6bbb4c70cc996945b2029ee0f1ba68d8410283309e0bf98825207ddc4b80136642273c875425628a3a22d1a9bd35e87a7777940503fc8cb92b5940047d95798ca758d8948403a95d2b0a5eb009ae0293081716e070850904}
\pessHexLine{22a990dba492fb331d27ddc7a3ccf82aee3183a7b04a4a8c74ab5d064907dd96f015cc294690ef586583794e8ec56c009b5832665adb25bb2ddc4fcac046beb092047a87a57cd0591e18a0c41a82ee1341f0870c06ac788ad90bc37204f01d667ac6f7f8e234f9c056ae13c1930bae0f807c0186f1041f0be178660544a0b3800f655d16b82ca0b34a16189c3288cbd3aa7844fad4eb1623646256b1134cb373}
\pessHexLine{0851dc22e4e1d28ed684f804c821446682b8cc7dce62d0227b4c592ba6c7abe726a7735d990e3cae6182709e09a00cba3fd127da8328035073c52c006bf3640ab75a53805e5b2abecf4ecdf53e2deb7d3ecaa8e0cc021d4eb92bdc106012488447d089fb7e9967032dcfbdc7e840143c3925f82e370aab6c00731398fd4fdb6de9abe31d25da5844a20647081a89d94e6a0e9f0abceb60584e305b4f814acac4}
\pessHexLine{f354421a308792c16a99f6ebc384c7fd73bc6abc98fc328b2e217e338dd4256e025978fb5a92612d8e8a8f43c8423cf3f4129a5523244fddc00cf09f80d7e8f634afefddf1b181cc6c8c54411cd1574d1aae0ef194688ef4723a703f20569b8033416d95046bc800a61dda01e84731afea68efddba6c24180877f50ab88825a660bebc02926655b6d42253e52420bd26ab0290491824c5351c37a1e790b9f1fd}
\pessHexLine{e6f626ee8f0e6479e9c084997cc82d75cc7ba6e3f51b161826d28e66b91f54313d0b1d65c70da4082f1503224d92b3da2ec70bcf2e70e3986136e3cb2ac0b3e059b7eae03d424c2c02c68d0ceb356234820aab2f4820291e900dc9cdaabb8f93a7c4b87acdfc1d506378266f5333dec11156923d4412cfb9c7580989c4ea2a2c5a638a8a363418fc8435df9fb9e0a2f4f16e5b823b87e3b11183a104d389a263}
\pessHexLine{aa19d30c52273ca02f932610364b6a709930370c33cc9a1bc9625e17772e8f0bb2d4dc21be174280222cc271a824fd60fe3c18ceacbd9065f400691ab686c8e31c8f98034632cb7c6adbebb154d4a1c0f551ba0d5039f853c2d463bd289b2dd838c2a4ab70f6a08e1855d571f59f25fa583f09708391c1f56c6262ec0ef5471e2ed0d81d9f13f71d5034cd0c734daa3e03a4f90657563300a9d20c91c571cb42}
\pessHexLine{351e2b86a704b504dce926d3150efa5ec5dd51a29481ffd55e5b8b60d142830182971bf859011d1e1ddb946de00f307d5802b78c218fc8e7784aca783fafeac20a8405148cb0b900d70b52c75ccdcab530e0ecc4520a5c21703e0b44d280c7470e99ab8dfe870bd5b3eae0fdcbc8d1ae0a60a63101e14a4ae6510e53600fda71adadc12cb3034d662e91f77df93ae0a20e8489fbb69861f35fc83de74b95cef9}
\pessHexLine{c2544a84470c63b29950a384903378217001a82ef7f0306104acc6c1ba5954af860a2b05856bf32a2f772d013aba0c2c080d86e96e306253b9b1dc01d664bc03268a4f958ed9f3ac50b008bdc090c2d8d4c5baa06e40aaa7109c27985a97b8ab0774a28526ed73302e9333533e0a9c28475660fe67df1fba67023b8f7b6a032033aff234af4545d1951a61003a026c14c513653ce3498e54c8dd6c87588a61ee}
\pessHexLine{008ea565d13ee75aecf76d949bd775969e044fefc06a011c7d9ffe8507dada0cdc07c8112c2314a96d302eb626758367e900cce18d3097bcc1f45aa1eb707ded836fa920405e197841603704236051eef87649c18f012579af01335be6e27ba98068e08ea5935db6ace16357683c2d8da67307bf1c9bb081c52e6de77ce3d986a433a84b702c25c955976c92f4989b098e4d666ed7a61caded56283c4da98b4c}
\pessHexLine{d6c6e464e6803546d70880c213d88886a1433746e5a5a5e7b4a051f09d22b01412f88ef6012fbba8f0b83b81430d2b7f816dcada6f30b54c9f636120de37639b72d17b048d26838cfdf29d679a81601298599a2cdc3a3cc14692071a1533621a8bef80e0649e3086cbae8ea77d9271e841c008267978a0331e146b093407a1d8b7657d2c5af8eafa977ab53d2a209859c5a3213070b1a8c4c60a13861530fbd3}
\pessHexLine{68203ca52a8c9c8e98a9b0039ef0d4018e15d398d525dd2aada760a29846d8aaaad485a732984a5e612b9dccdc276ca07ade080c6183c766da2bcf1f82fce1e3099ae635de5d5fd467b416019654b4c28775522444f9a658fe06a117a1a1b91a79aa54f0f80a8b2a018f1aa0fce06ac7c331b30ac110aeea4989897e03161451f0fc1b9eeb84e18e5e22e9b18e39fa86794f98a35982222bee57da08ea8f28ec}
\pessHexLine{c148e6d59d9602808d21b0719b19f303301e28a1b04a62b5a0f41250862726a043b07e09f03c3a171ed426c59c1b29cc0a5d277334062e0317e15914a5150de45799e4cfc5051e4fef40b4c0be7886c44678999c017830cc0a3308f3c5add077baf5eb78123dc2a174cc116e807ed06e648b0d28ddc2bdb528134bd7d9d258d6381823c0f3ace24654480bfa10874e09b26a2cdf5052c7aa3d1832e6557b2180}
\pessHexLine{bd4c2b7007b040e30c3e91e967cc6dd188559589af9259b0b3ea0e5b5ca767c511f12a972d5462ee214b33cb0646c0aa872ce6065fa030a43969983e8c3370479f9bc45d0a6dc1f8feb5e9af4e3ada74eae0a958795a004454fc576b307a7c99d2f832f812975ca7840723f751e4004a09ed92c910e09f554f10cbe1f4298f2d1ec15c075bc3bc102d54a18b4094d02682e6e13b11ef305b55172548ae0c859e}
\pessHexLine{a66b5a375881b226c20afc9ca67e37f464331b1c4118c525353829c7408409d10a980a1422001bae3b4530a08eb8969dcea25a1d6b0421204d59dc5feb512dc15a98a2058a15b945136d8135799eac35340526c9219c4261e23217c283063bc9b040d9a514c66abc3ea8e8575b6b393d6ac36c15e0124c37c41c1073a523e8be2fe8250b4e6913261efe2c64d69c12b983cbe6caabe997d4f4b4b6913374889b}
\pessHexLine{60ca3cbe637c35aceecc9d65df11c024e6c973cfa971998ac1bc789559c2d1c3af0051eb38ad8bbcee747157948ade03a8ec775b4009ba20c019c1fbbd69889bdc170c983888b598347033b172bd01d1a055f88f6955a3ac55755acac81d72c047c9dc022d9b060a023089b09ea63c797b80d328394209d89706b24640805b5513eadef60bfa2799069e1b4bac889d65e6291eba11700cf49d96063607bac00c}
\pessHexLine{431e70939d8ed6a04f59238ce585988d3fa1e800975f7cbeb9dab4fbfb7a1e892b40337b8d6509e009c10358c0ae96ae3805dfc833a4999335727fd99bc2f0ed99040932dd653daff3bbe3f27cc0ae6036d276a5d752bcb5181643b48ae1848ff22d69cc206511cc787a83e0b381390b781860d9795597b5cd22f717816bf0ffb544df1048e02e0aa63d8f9509b285a0989459a5d02170a7cd280656ee2bc5a9}
\pessHexLine{f3040ffa8e0f200620ba8636ac84cd04348d8906b76e3d8f9625e685f18857d69e25b6048c1c312d190ca866d6b80f4baa80437845d38301609ef19c0df758812e4257795e4dfa027cc06a7bb0c0d604cfe9fa88e904be0c4e82216666a774535be40fc9a09bddf9a12ca0d7168019654818fac869673b1e9a063388b6752cfa0292cc8c1ca63934f02d669375804630fa258587dde5232c09ce04c6068385a3}
\pessHexLine{b5a4c506419875c7a5004f4028851d68e61df0bc1d264be0de838799106bb7056d23ae2bb0c209e6a383db72405911e111b4104e059321c31b1aa277cbe3fef0f8cd90c03385d301c3fa8589f2c3a65e1d710fc41330eb2cb8b567b9e78621c1ac708830c03b08fec08c2c08e4bcae1e7314a424b42c4051e1dfe050e795fde92e1e25be00f7729fdc725300f3b3f03c98b388338e85d808508ad73c20890026}
\pessHexLine{9564f12ee1f94f3880004e30afeb3cb307f1834b5c4c69c04755a30c501797e2b913cafa0d4058605d78279e88d2fd0618387fe252388b6bcd6bfbf1fae698a3223af2ac1a9af2fc41034008b035c4307050ee1460c4b4ec40b53053420071ae25441900930889f292ae7dddfd128fea15c2257ad64e312082b27165ca3259d244d0eea298d58361eccb6e08d6fce78963d19f72812b036b34f3fa86326fe767}
\pessHexLine{cd1c6bce72ab0fb0cd70ed59e4423c2e78e83ec1b624301ee83fe688336458da76156129b0725a714b2a8f3278010f40c36449e450e0ddccc786cbe04195cc537d8dbb88c9d08b127359d159ab997da7b3074c5f083ca3255b0a9c16d84a062df420683cd1ec3582758ab1181ec0481d62b85592276ce030bd0280e51d205d91a976f31a2ff6bab9795d150b947063a7020a110fa700d002fc2d14e63ef0a555}
\pessHexLine{99a976c6836920f2b85cb95e0c0ab9e051de6e77477b064501753b5141ae035749136ca024a00505408a0e85ff07ac64cd5b96e26ef0a1a94feb03a035ac7db142d7f9820d401b301d06d0f0ec3239a270e0018e574d08160252fd314c1ead333619af537fdaabcfd746f859d0b8ab3771778a1abc06c62f49617a9b549a87c7068c93406305b3a8c287c00a7972b000b56b2e55736da55306df8b792396349e}
\pessHexLine{96a5b2a08b9a696edeb380aeb4c0218d17cfd890d1a38d79a6d580b1c600665f1aabb6e0b558b2c230b16495b69135538fa7b760fb73f5993bc6563bf42e0f795bbc13a66dab0e6c0093c4f2c2069ed775a47a885160c8f36ab94c948ecf3ff50b32f04dbc244064bab204626534ab24035630d99aa567babef604107ccccc8002966e0e0c44c52575c36ac6c9294f6065964b56303b2ee54bc1b8d760f17de7}
\pessHexLine{c1c6936046aaf31d4f3bb57edd51f1220850182b6c58a7f284f9c361b1a62dd8220bcdf2b050339820404700bfac579e35ef183106a12fc299014d577a2161c15b01ec97549e6f9468ae4d2aa0ae80d0d3f05d39c0e46507a8dba34f44a108b367cab0eb2c73913a5ef3205968179ec92fe9bb3df2d8358240ca0e96ce93d52c8cc9f4041ebea72765b227a26f6599ca9873616964e050a73bb24d39992df1a0}
\pessHexLine{0b265f4f0ad325f8635ed204f761b9280a73667590080ca8585daf86e0650020e20aaa41106c00be3c344128001b5dd677bcc56531b72d8020abbb8050f2cc3d8009e662e88b51e253faad71d80befd5f0d9268baf6219799d53b50b7eed3849c3f05c283468f851de13c442efc0ed9667fc3bc3cc05ee5c77a6f3ac49c9c3ec21b9c0822c7805d985454d27bd1878801a0e8db909863554ab32dc4053897b13}
\pessHexLine{4ef3557875524d36371e4d96b2b3bcf701d15f746961469e970c62a649c18cc8709e0812ac6c1a59712922c68392e7fe122ab04b7a4c6b794a1578b32f660263cc66618e5c5416ed8fa754e021071be2693f802fc13a0e0eb31d00859b3c3ceb0bab8433aab0c2c21536b0069227bb0022ded77c52e7185e3a39a6f935c003402196f2744eb2825e4c5d5f402fe3330ccb08b2ec26cc0364b3f0ae9da69d5a52}
\pessHexLine{76a815710438fb83efceb2183a681b0b0b302b44816202c41803a5b0720d97e658ec2da0670b3eb4302c77322fe93bde5e12ac6419f07f190c1c83a15b64d5579e6bc6e059a241de86e31015b4037ae12d48c261568264e2bf96c6ed6a73b41f42d80c9415adee584f52818ed2e7237a271ba4725d52e0c8446c11b8a822dc5496cd91f8b9f15e97055d37e8c61db8f97124803700a90f122e8957a4f8c0c424}
\pessHexLine{38c61c1ad09e8777847fc2fcb47d6e17574f15ba9737f594ea9228eb549e4402cfdc3cf624b850107c249cb48878a445b73a203fde75a795eccfeaf03611d757b9e1514770b2859587fef6e1137df07fbcc6a121e8f4ac0be13cb3da2f2cdc29500420a686b1c39c640d56b87e538dc7b0831a697868bba8eff8628948a2cf952083f94ed8e200603557c64a0161d5883e3cd2ef1a73053d4f0414d5d30a74a6}
\pessHexLine{8a4b3ee5eee6e638e71b38cb23ded80056a284015a16005e182fc76f741d08032c4033718af9381d7a95859259d925b396c4bcb67e9df478f19715cc8453cc19e940c1aaeff015cd4716ed838736b9637807dbd2007bb0c0d8d00701602aeb28f592b2a33da514b491089cd2726707b483f72bf42b10dca2ebd8c34ef09c45e19a4ace00bb9205af236ba7ab2592f761937faefbe3d283acd1e119b3bacca3a5}
\pessHexLine{0e861e58658255397b77486c9443304c670f025d2c102624bcb9d67681927003f2c4e2526c992b78228a4a27e83a1e90865977f0c3024315548982489e14bec0f5c0e6fb1b19597f717249a507ebb58c2ff6b582b9019f04c78529cdf2a0b2af1e828856c09e4154113d31a8acb408daaaf0225ca9ee3ccf8536519fa0f3d56e771419b83cae58eca6b05ab6e1e92247d70173d01a1ecc62c27a804fc7bb645a}
\pessHexLine{1e4e9501fe091e0e02285b50cc32a423d7732402569efbe469e62a5964b60592930c56c6740f3017303516a508d009e4993ba6f4b356fa7412f089d6f3cd5ef8cd06aa09e86ae1a779fd124f79940e23daa5864050f1bd2ac88af0c15bc612e61b8b2b64b050004fb3a072f7f9ac048ee01d3cc0984dea7ed8105e5944a50bbc3108ee875750f1d43833012d9c5ae82ba504f82011939ad776b61e112b083250}
\pessHexLine{24575493544c10e3b957a0cdea8d095c3646b000f933dad7a09859619d05e2c56c63b9eb796587c20ca741372ae758a811a05562c404a6a0e5718c02d7253a9779d805b03d035dfa0a8dc0d2ad7554cdbac45315281e5452cde9b292e106360b9259b03d982357365973599a50bbfeb24a801b4c94e861b02cf0ac01007c0234e5b967115628bcd85666e616304966d0e7cd870079bab08ea4925c8dc44781df}
\pessHexLine{f91858e7c3d4c6a44af01604b36889c1c50a9d7db2eb51711f70f58a60ce43834563eef0da0ff4a78167430758a0389f447fe109a00530953511b68b0e51fd45ac0b1a1f8ba0f72672047d0b00ad60318ada783e83574881e4ca2a4148800713cb70f5255d65b1d2f1187c04e888866e20c5a7a93dc1f8a5df4a860532611873443766d100f63b6eeac0f683c404e3cd688af78b28cff09959e55e3bc0d4b45a}
\pessHexLine{f5bbed5905ba4e8213b2b006ab8002c560c012ab5cf66749b823c6350a008052abeecb8d45c71252bceb29c165aeefeb13c7d0b12a16e62be208024ce60d5e8deb871101157015c0a303f5863163aab15655079c55551702dca20c935b1f0f5a3fd5dd7d3f1f576e0bf0ec40bd00dc4d066694850aac1359e416d186f91ef04dd2e488b9e6321c1f4f0a6a5e7cc2da75eb949e9f9f42573157bbf4ab264d0750}
\pessHexLine{e91082d0ac300b43f13caf2a58921eb8c17400d15c70066dd5cc6792759dd21fb677bbcd318be34dac4c87645d3fc7c23cac56c5dd6d0367cf434d0eb14d3031cb2bb8bf087fccf463e0dbbef2d03aad1f3099ae8e6eef02c2015163c55a2052cfcbca240928af0d2aac900eb6e5c1c1331767a2805175ccd1ec108d4ca90b7e62b8c5f768e144f222a78880d917eb66ddeaa4530331543e469e578bbe532aa6}
\pessHexLine{961b0bc5cbe60bef29623117e6f5947975af361febf5edfea4246a0d1e3314c32979ab088b7080f354925330570126ae81833ae66fabcc8b9231ab595f18e017f0452f8184cbf53d6378268c87ac9a06ef408c14ce600815379858688b1caf0553b3565d62c59ea47c952a595e4fbdf4853f4472e337778f5983bcf4b9c9aedf85c4e40f42d0f1f1aea384f892250f9d68d21c405951a351f8a6ceb26c6563c5}
\pessHexLine{a88568f6c376f76bdc95bf6e779fe3d5e6bf4ebd50884c62e57d0c70b83c49c8226a91e5d4746ce0c55c17624808f87fee1139fcad372cc3040fe2a6ca1c9da93e25b1358161e52ae975327c99e16dd7b07f9843868f0194b591b9233014c1db6b83cbc2b354b9a8bcfa6ec11bfc58ea916900c2f5277881fb9366f1b890e0bb151c8de709888e3747621499466e5406260af856499ca0597271c134fe27ef60}
\pessHexLine{3e0d65fd1954968d4cdce4cc7d3e1480241803ef2f641a447f0559bfefcb72ff92975bc9c4db393de6af5da1f01c7d8102b0646a4404ed9a6a2c1fec2a8b31478c1c2f34d246ebc4eb4ad0e93cd589284a249ae1fa9dd02b34fe78bdd96f38778ef6d08366dd3f5808cbcd4ad6b08053978ea7be13505df6bcb0d8e6e8581700000cde97d7a9d3091a8098351f7a018878399ed68e69ec0ddc580910b20ad3ec}
\pessHexLine{8ff9165d88e259c757c29a58fdd6a25fc19d9843c903330b187ad86b3b14943c2a2b21b9c808681200119cb67d2964503ee6238087003bd05c3b9826b3576cb42ab3aa0e0bbd21b0776b74bede6e7f3e02b7805b1de6114b9c044ec9c4b2778897a2d1c36884e314c05e30a845b1542c3c210f8330412402bea7352a4f6b67d8d061d6cad24aedcf9bb31068cc96c5d8097284b05ce0628127c983e34d5a4013}
\pessHexLine{af79459be6d5cf6b349ec010d8b81736c345f344b06695b508d71378414c00d17620dce8e3a6101f59062ceb8e5789c209f352e9bc30690f0963670c4c69e05aae4a04af4a4d9821a5028df0b431026266956840ccc8235bb63ffe4466cfec06cd3b536b5ba3f334306704a4000783d0e5b91c6622531923cb8400e0d4a4797f0c51b4f6bc07cdf3e0108845ac19f3d9a5059a79b87ee2116569de4b15580e8b}
\pessHexLine{87c132b09692bec1f02c33c165bf13cc93631a83cb1b3642e4b2b2491872de5836af6dc84a3a873b5c88535d7fb3a6169a297fc9f0881f40074223f34f0ccb5c03446b8003e682709f3605e730bb272be78ceafc079c503c7206702cae1ace7baf79728bdbb59e4721242f14c0e71a190d68044842478fec2ab0adb6e81cd07a6bc41ad5af8f0bbcf5f825006991200044c3976146222e1b09e82afbda6b0dbf}
\pessHexLine{32ad859550b8cc2c30931149bc51cdaf5178b129e0a3d23c9ac72a2e0ecc8c855f58a1cc2acd73373c960d3880f9042b959d63890178fa8e87d260260bb1b27702077c77548f8c1f205a0531e219974e59cb0b111adc4c54ac589b241caf0772f43c26022c09c1aa78372497351654b2e8dae97297049b357062e0f1c61a9e2080b775e85f5efcc07ad8b1c043a0133dfc1ba884ec43787ffa32bba510fdf62e}
\pessHexLine{017c9cd53eec2cef46d099a530f08d85797b5af8925be4de189c5069de1acdd3f50e418c49e9204030a7d0445a70e91751abf1ae2250370d9c1352e4a569304d1f79715464e20ba236ef2e71e4da0d4a79d2c603977944d0ec179ceb05af8443719e5b5f8c123c234407cbe5011b3b0df78a18c1ebdd79a4af2f9dc53bea12a70c2fac91de2fa9bbbbc63c3d5bfad5b6c298954bbca83ef5db9bd225409ba0f0}
\pessHexLine{87aac8bb9a2b1aef25b97e0083c899b5a5796bc12280bdd779e25b45c7221f824b81bcbbadbf7b6538ee62a297084f4057085a95c596b3c6542a2c7eca352a0d40e6171664862da5a375ca2642945ccf51aab82680ac246bd8800a28cb4a9545285ef12841950baf0fc69b559ecc9501304c9905b87376194be685b62e037163cef0c809468e15b279b667b863c360803d93293a9ee0c3ecb1bc644468f4bf35}
\pessHexLine{0b26783676c179d6c1e2ca18ed5cf0703bab3eb97ec73661544b8720e6facbef3861787c2209de9a0c60bde447b96c7f58c13b59770192083cdec85be7f0b908bc3cb8ea5227e05658539af7dd105322ee4bcd0c1d785dde356e2269b55bd65a5efdb2bd3a3b870c3ca89be31decc581b5714f04f1de774cebe4c2289c4a601e8346b8ac90c9d5f1630d4bbba06b57287d7d94b52b313d2ad70be1c3307a851e}
\pessHexLine{85651f0aaf22665921d9172b60153b1e20343ab120680d021f0c142f57a83bbb06d465ded5caba8060c5ac90e97aa3149a812a49ab0542158c107c1986c14a65a0e870df68c65b7ce20a8d17ee8d7791079f601afd177619d39315f901211542317a373135b3b2ba576375125b44c52782c033174a3c41e79be343ecd25a383618a4e576a1eab837c33a0d096e0dac3d982030da9ebba4bc853962f67a5e97cc}
\pessHexLine{5acff013e1097acfa187285c65d0bc981dd41f1cc4213c01908b647c15252bdf92036e2d8e45f379522182eeb50c2e2f9c776a85eab36338d5c26b73cd9b69693cdcd7311ba09a883f8263f11a260c755fd7ddb5c62b49c180986788c005a6be34b0fd86d76990e4e9254c5e84762e9b57c21dc3b456cc67d178b382b221c215f0c09362e103e165c7135d255957c292c643918572043b3088bc1840750dee46}
\pessHexLine{f0768faeb2d407c8a3c92c90ca642e1e25941ae448f034812a8a27ae4092e40a7dff76e4cf815c405b11f158218f8c995509b825cb6bef8a00a115bc995d207ae6e473a7fbaa9d30676359bb6dc1ff4cde27c45469963ef01d8fe5cb842f004b15bce6cf65f422cbd1685ebc87080ad88177e03543e8751e04946ee12b4fcf32669e8742bcb55ca1e77903d83e2f798e4cfce10105dec19345f1881e001ae001}
\pessHexLine{c2580d64d48470a14d18088fe18c244a638802181a987029ce66981b8f18b5a653e51a0f3c0ebe10fd5a98b706e05804af61e0967de8ec5479c2e1a6b2b33d0a0427d73cef75ae2e28269df7eb55cca04fbc2e0c1c3ce94a3c2279375b349a8bafccbe10a056414da9fa7530b9d1fbd848ab59aba204a32ca71e8f2836442bdee5c703eeacdcd6e86e038bac626c59ab0b31d22866324fa8bcd8efe1bdb220c2}
\pessHexLine{81b94a7d510feb02472591c6b1e87f8abc57c1451bb5e9af09079d61b11a5e866ee3949a9b1af7238e9b6b43b6e3298bd4984518107b43818979c4092735a21faf1be6d11c550ca216fca64b60b3a230a764825b0c993fe7773ec19059a22fb1e83e93f8121004eb2a9adabbe4a040fa4beb3a4355aef65fcaaa5c55c1799a34a76a243dd3e2cd4373414461786310860bde3381bbc199c4c4eabb4cf996b181}
\pessHexLine{6eb044073e0ad84e320fa84e55591cb41d5f4b01a3349d029308e837c34ac0e0f0968b1580b42cd7054b17cc49ad21f0c879ce3c66653b2bb8a0ddd49c9e77c7e763787b9ccb3cefe94572c67700cfc9042e5dc070e1e9c1573a26ad5827606f39f04a75de03046203e7a1e7149d414f204dd75fac06bfc4931a41f06a6d6094fe481dcf8d70c3dff7c9228af57cbce7419cdc6075214c2d77bddf7cbc0617eb}
\pessHexLine{cfca5f8e57050923820fbc37c3602c1c239ae2e5ecd581ced4daaf0d395e7981ae300d51af185e60a3fa4a4dcb3a4f8f7ceae432d011baad028755ef30c13140e860dec605300f2a4ab85d22824be4da9b2d5a350ddfe5cb5411dcfed6a2c3c1c8a3deb4803fcc49f270df1ae604e80eaa22320803486dc7fb23592da653d9057aa9d0224c037609473075d94e4f845eecf7f5f3cdf1958a194e00e88a0b0e88}
\pessHexLine{fa41785d5d7f8b00b7f6b5e452b44dbc70072307345245f3ac68942d0f72f919556379de805040e6708b30dccc4b2f616d707a4160ea309b80f56d31db3bdbf5fc4b76aa4f69b7ac28c86bd026d4d1d5bfdda1178fca7ec253442e37166fa483bff32c20559989c5fa81d571919937c735664d0acb23ebdcab4454e13efd488afec86586dc4de2adb0f89a9ab9c4c1da9b4e3ac419e257ee84d6c4ea63ad4065}
\pessHexLine{e7931019668c3730bc5ff6d141dd95cd7ee4f9999d65620a9e35341a54fc1fd6deadc9b2e3b8d2fc498cfbe591844891d6640b02382db37e8b2b5133854aa85010c9f9f5b3be9d55a87d4ee63927ad472609c2353df7de11ee6b45b8af85bbd8d1969588bc902b15c7f486b98e340a4641ca87d50bcb9d52d2f3640d6d43bff9ddbb8f9f7e98ed543e0e5b057d593363a7e755e915917ae520219b5295849b13}
\pessHexLine{bdd03761d65d8f53bca5f98c09d9fcb567fb9518bf7dffb7a7a38be6eb95156d80aa757a4fa60235e9815ce86533322526a5ad5b19934859344b84bb7be41a04792a0771e64eb0dfbd3ba506a13b43db8d1b26d19dda39a1169a5695485951f6a1e697f116c1c4418c0e1354c358603f49bfbd16e6b24469c198a31b14e107316023a0322ca8458f44eba6ddf5981b14821abeee7e883129eb756b98fcbd13e9}
\pessHexLine{98d23b4b63ab7a0b5b9bb60263567371724707f1e6a840c02c7391e9acc2ee58aa0021ce7468d40bf6baafe350af84fa63fbf987d3e1ac3b8623b4d628415a642d68bb08dfa916d3d0d6070eec4218de8d81c4b2366d404b4318eb748cf04a9c3f7145fbe17c64210eb4f3c45e5e293b725260ebe20a710942f72944668dcf0e394547bbf81014635051ec71b6766f3d7cfbf1dd8f9746a7d117d5438cde84f6}
\pessHexLine{0497067e1e5cf36d6b38570a7b8bfa819fba52c146a52f1a08aeca48bc13e9bbf549b0efbc6f7d8989938986f0933edbe2b25948b7601966b6b8f431056ef54bd589744c435574f052e750bdbf13ec42f94dfc2357a54f2b1046e5ab6259cc09d1eb322a1db546d98779ca8cdb4cc2b74c8070cf5ad638695fbf12e7afe7f37a7d5a0e58869d7a88a4e596910340cf4ebf81c8ba6f958311a86ce7c87e77acb3}
\pessHexLine{7d50ee4db9b77b2fefc8dd278143fdec8a038051e511251ed308b33afd7023e2ae2c806abf765147d269d386027cc916a1f6fcea03fd6ab9b43e9c78aa5240a7c68903785ae61d7313b852d1a8acbf2f56e530c1f6dab934b852f3192b363556640e1f05fa1d878fa7d332ece8fb62081b0327a599c5cd91d2905135c596dd58f14ac66ecdec7465efed3c2ae9f518817a14eef902e0e7532b825ea4135450e6}
\pessHexLine{c9c332f5d2f49b97a23708ace5cc3dcdd2c19fd9ef26e6a8ca0594c52d35997bf1de1d4df3e7838da0057014a22976687ba6f1087934ed252d19f4c955b856ec19959ac6192e1e455a9e9cbd1697ee44bbdac55d98c42e5182a98211b58b37d22582745a3855c8d519e5dc8e1c277e67b18b30f784a180d5ab48b6be1ae98ba1da6f85d97e3e5b1efa63cedb203b9caab808bac211716d71e41d987cf358d6b5}
\pessHexLine{a31f48dbb60efd5ac1d284eefaba1beb9b771fc72fef4e38cca20f16c910f825364bd58bc36dd545c1f730b5cae3ea95c1bf6594cfc5e14417953fe83d4ae96eb00b56209885e9155e43c18a1522a6ce9c5bd7436c64ffaa2073cb6ee12b860e9b30bcf6de6a1e7fc9f65aa4630942183fbdbb48834d1c6608f20bf86803315b86d01fbe655d981666ba30c3647fe981f5f68576adf809eca8d6f25a71fcbafa}
\pessHexLine{ae6fdcb7325f5a22a0e550264f226e454b4420591b4ea90405a136698c13e6db5c92239fd4365362c1ba7937d88b89792619f431c6ac4215226f0c8834b408e1fa46ffd4a97cea33f61a32974416d5be40abc116eb5ff16eb4671b8e63e97f4df59e237bbf970a7d17ddd21ab3511cd8395b92b24b45e60a53896aa83841185a496c44fd8b2a0ed6de0d78790284a48d3d348f6c801f56eecc1c55cb3abdc592}
\pessHexLine{b8eb1f28a51bfa44949c19b3cbaa6dc988d9fa57427d1671fca67d98879dc2d5c029826ee1e8b85f4a8fc2361638165006aa08b532d2300302c522ca8e4323d110d582c6ac76acee0d115f9e63309e72e814217fcee63a8054b4f8316ae11bed02ce5f55d654d5908fecc798e4e032cc7d1d02bd13f3c5f41466e42272261f8682e8a023621a95a84d9b1c428b2e724f33fd082245029202960cf9698fd31773}
\pessHexLine{3be6b105ffd0de7dadd9092b98a69ae80b6a7186b11b6dfaca2815755cd46ed9ac12ab82def488ca2834c41c1eefaea6fd8658575878a1c8aba0a6eb2170318b5c97544f3768d5d7abe330ab9f628edc746bc3e044a61cae152a4abbde10f1e5298065fc05588fb346758331912842a3df043741ec196bdc5e89cb2e5e82476e7c2795773183f8a6c77c455b9a3baf850c6edf3e71a67228b4e070b2b4cf072a}
\pessHexLine{133bb5c346602358509479ac565811a5d166b56f887a31c088a1ba51b53906bef1a3da4cb0abde2adb555c1b554b0baa5742e218c9cdc3755a71ad6300e241b83f7d98eb1f27a6b195ab430ebbd3416d8c13c141a62c9964b1a3de65a7c9c977891d8f1ea19855c3e40c10218f341e84fbcbfaf142e60199a58d32a5303dd7cc3646549ef1f24a5a4c698dbc048cab5d415f5b7198c58b5476a5d5f0e8e1ceef}
\pessHexLine{11b612a7c8674e3446a4eebc2a363d435c22c6367117b12d083e778b74bbbe1de33a46af7a37ef1e84ba1c3638cc574cf66cabc1e79855994ba8d275f07a9b9bf907dfc4efc510a390bc36abd6c6616c24c4722718762a17d69a5e082e0dbaf8024ab7cafd1d8140214b6db0a0ecc9a829f71085a98ecd59f146749f1377262b6fc73af6f9b9f1423f9533013c1fa62066899eaf8ee5a5d7e637d930698d16d8}
\pessHexLine{4635d9a946a124af84aed5696a99f7437df3f4e34f4f3f5fc108aeff0b270746687970a93c56cbb37681d820c4257c6931d608051ebaf00d29cca30e66f8bdbf1ff139a59cee78949350558f74604615f92a52e80e8fd47e5c8b0a2d1510a75119ec7e0dc64445ea84108355725ff7c3fda59dce29388b1408d37f1ee9c314d2c4b0cc73a1d28612261c85c647511481d04a9ba4d29b03e2b82a5c7f3fd40bd5}
\pessHexLine{0a5a660eef2ae7b4e9841c22aa74535c2ba80e8a7962ea8991d24a05230174aab6c120d12b7dd607e15ea82c888b5a15ae4ee32f224803dda2aa9fdac50bcd910ff5f3911db0362684b7f42f2abd74ccf1ea8385f2fdfacf5fd6f928a1e935328210c571d84cd0ef262e1c1d538ac5d4162deabbfabb16bfc62e28baf558cd25bde598ee843b24d7cf7944fbcb8e82dd3bd7e2dd465c5055c08548d28c18971b}
\pessHexLine{2d14d4298c6817b7ae0838687da474e8a63f8a75a97d3b44d968c1d7ffafcf17c6595998f35fa7c26287a8a4d52ede09f537fdbb2665877891618abddec98f7f5c6dbe7ff761fd0ed5f013cb1a8758ab771c4da87015ebad9689c1aa175168a186aef7a77406ab127ff485fb542e2970a558e30d117fb99c9564f308d9a22baf9cc13150a709798a9ae8012139d86ba6e06dcae9c840ca3f5ab8fa7e4100a73c}
\pessHexLine{8e7849ffe761f7b3e9932a889479a632f5b2c470441e42cbe84c39d8d6808c85e1f5a8cadcdc0629c1e5c7f110983b09c40e332a1eb9cd36bd427f18d9561337c2b8dd2031aadf2009354c2134b47e631133995d3078b9ed1ec7bb122b4ff4100d7c41d6842938d4eb96f34c22601f9117161cc2d05c2744ae09f5e41e95026dc11a1ec77b915c70559ba6aa52ef99066428f5e462516cad7c0550e1a9627ffa}
\pessHexLine{685d0c542551200affecb98758c61b42d2eb78212081f0e121a58f2b774b75085b69b1e452990dd5578c3c1bee3c868edae88b3ec156c1d5f216177b434451b0f34187151e30165d0cd1d3623178c1fe227a15d680d39cfeaa5767368d55264dfdc976cc8aa159e9477d1cf1054d69da851e89fe2838dbf750060db855215c23aaa78c87c86903e5db540c46d0352e9c9e04a8e29c8f435e378f3a34e726fe54}
\pessHexLine{c3f899f890d8590a9c71dcaf0d4831563e13835702648a2fe30eaca4ea29d0e676c46336f25273376acb2b35a3d49cb14263bc1bf090b3d8b93649d66e586267c98c209e66501b57790627d239743bd69fdbc7bf1d36eba7d69fad8c5df2042f2816f0ebb8cd08959e2ad487f043f25e6b2523719694f08630b032f8d41ff3836017b63055afbfd7c52ca6b2e9c4735b5bbd60d54dcf5a55bd37b6a29ec449d8}
\pessHexLine{cc70a167c180185f3fce39877a412c5581502a63ea70a2f1b099711781c4c44f2540ac5ad0226f7a36b433230e3153945b454bccbbed3b9befcf4f7fbfc2eb3dacc3f20a7fcac49c4d41d6570fd53183cb42a2aa3bcc5862178a7d85087c6a0e9507bcf1ee14bf2ff60457bcb258eebc0c6dd9dabf2d0dabfc421363c3631d30eb561285852c0b056b8bd276e34b541a9ffbdee9c0978017c419ddb0a492869f}
\pessHexLine{149d4b21d041ecdd5085db0e355ae17983073ad3e68036014f218eb601def7d2ca39dc2b4d3e7d81606c75e294b4c12210a0dc6f448090aad1a61c033b6b8794e15a899e796d7d874843be8797ce718f11999312d6cac2e77ab3a18d26d65890608ebe8b47e8a1518de9cc34958344432f45a50bcd464291ebabd2c3fd982f9411b885f7098e3282208476576a81716b27d02b3e09555849fc04a9cd3cb17bb1}
\pessHexLine{c07967cb186f5941974f79ec7a6c38055604d704b045ce73472f6667dae403a2ed7ab7cc71540ee1c3806f6a69277d94f838ded51611c554852dfa093d0c3cd1a6aa6211d35c1877ec65518eab685667667e3ad3312af361410d4b4d8f0332a57252f6b3b10ffc98b443049898c8eb74f4eb6f0b73a2c3d385a90caeb6ace1286e8fb0dfa87a19d5bee17d5edc3a61eb83c451e7aac0b64a2b4bb4687704fc94}
\pessHexLine{0ac37e7e22ffa0248b8c8ea75d425f4eeb6bdf3d1ef81aee2abfd11760d13241b710c79a88e2a96a9e3e2522d101330f2d96a47d600e2982127c54994c1b91c63b21ffeda330856afcbfa9eafe707ea9c875852389d8158c7093734787ac96a7f282afa6eda9775943465ad320f527b86f0666f6e8e0dd0bf9d9cfeee96c0d54da3e161fdee6c36cfd64bafe9403b0ef547a0be88009b6ce9690a1ef21191fc4}
\pessHexLine{6dbc5e85c08c7f1cef7a912a95d6e603ba0ed5fbad3d86cdabe0bed6aa48606b19a741e17ff4d426f6e8ab8d84c5680077df0e78b4845e453b4e73629f0dd19f32c0f611c32a2c75628dcc3e727cc03097ad0ce7d1e52caa3de8885dee0ec23fcec92f65bec5f5aa60ee329d010955d6a49faee27bf8106a9f1d7d33ccf7b9b57c5842c50c4d080ea3da25d6733bd8bfffd23e7cfae5c78b5acff87bdc62622a}
\pessHexLine{44466c520b03e5dc4338104fc9c38e7760c080646372c287756ef1fe36bcdef7c3602f7603070d532560d0a31b7cb2fed07c2d193faa0c3d228f8b297631507c5437fd7f4ab402a55a2d7722f21a3fbbf59c14effc485940b0fb43b7a20e863fc43767d2873286f6cca48fd6312664e2487533e23399050adbbd031fa25d08562ffd1c6e75910dd5caa055230c553bd493bd4a22620bdd688572493aa3638a92}
\pessHexLine{6b44910b41b6d8ee87ba2e43dcd568a927ad7c61c93cb80a5506f187b2e414b7a0399acc83efad304846a1c44333c49fc2bda3e3c3ede1e7a345eeecfd35c6da485277d54e51ce56c41a70ab3afafd2d6d30d96dfd43f144a30db2378c02257f83bdd3dbc25d61a71ac5699bd59ea361c484a0df025df19893e31ea986a31bdd707b9af569954d07773f1c58c6e8cbdb825e0f83e9c1b21d2b4ecc31b6100a2d}
\pessHexLine{503b44af928aa04d530144823e097a8f20a84d1fb1923bcaa2dcebbc2deaef3f30ca7896e4f2fa2a6832268e26c189017b62d121b16db1a8be62e3feb12c14d5f57cd635d5c4828b3c4aeef1ad71afbc4adc10901174cb82354216c21768f56c155d5cce8b43998b394e6c0cc25c8cdceabbf6628b36520a6f7cc957e3beec0f2dcf3950bcdf4b6f4fa9390624d555a6a677082b0a6385a4fcc7f8c042423e30}
\pessHexLine{948b93d21b57efcb3344a1423f6960d8f44a278eb6371d0526680975a4229b008715b2da5eb58a8b8a85fc65a770d8f9b6b017f00647d2c9d56e179010b2575eb5260b830f0e4b8678759e255474a0b5c237edb39b9b1e7d712b423ade16f2459675790773181a3324e5c0f748392a1b8953edccd51d4acabd04d43195807062cb813375bbfd326f0bfbd7f5f1c78b17bc161247faa6a32a0dd280dffb4ec2c7}
\pessHexLine{e271e02b8e52c5504a43dca6a94e3afd6a222363a26269deb886fffaf16c9824e6c85168c779c0a26cdf06ae4cb177ea306844db441418ce5512e687c83dd88e2707d6c86f8d797185e64dd3c6437c2dd1a38b101372e1dc2734de6b56aaadfa75389a42fd5a98c1092547339027bdc3eab0bec166647efae1d411231c1045db16ea35fa8a39158e0e958e695bd6936c6bedb4bdf69ef5ff947155cf9833cbca}
\pessHexLine{9635a77be13e727e7a8577a252e0aa1c56e0bfe4f4b6380f309156fc860bae19c5e1e387a991d3d7d356a1bd3707c729da9dd573dc325d453b06cf55b068323356a0517990c949e5df86f1bc00788fa6235083a045332dae79782152f7ee15cec3adf515cb3994c48392a847e609f574bd45d1c824f43bf4d7aa240bc305d1110620cc1261d612eea67b41d9361f0484bf7da5376558176884c2a3afac80a0ef}
\pessHexLine{88623223ab1e8b5ce174cb517f1156d1c3e5091e4af4e918b3f783582f0f5304a93a5a302a8af5d039339dc92d8e1cc0a72d36f0f9dc2c45810614ee1ccabb53ff33b27b10efe2006c8f2ebaa61fa9476961b74a370e06f098c66afb23e6a2fa89a5294af3fa70221e55bfc5a4eff21ecb383acb9fc7c34fed75417c05fd3a95c5a9e5c79564162cb79cf1af90c1c853efae2372eab0a3f51cb98bedd7b6ef41}
\pessHexLine{b9e76897ae76e84967c78cb63076d0b34402a05249dd0a3e70a78af229da72d9ab640963659a214593cb3dc073447b89b09a08af734e0cc2ea2d8af17b83c19a22cf8e939d38be369e07bbd28b241cb45d16e0298a6df5ef3f0a7802fd5ce4c7c924d22e4ee87e92b05cb6c8c0ab24e0c209bc48c61ae67f6819d15b670e68eb93d77bcfa62572b5bbb50cd760795b64db6643ee36383a32f712389c81be5861}
\pessHexLine{1bed44df5656da54b928986c0983d9792f98febabd729ea8b4c452d1c72fd872089386bc598593617efd19a6a36899a8f6fa6a95b0b084ce7bd0945bc71d6ec898e2f5f99e4aa873386430b6cf7d39675a9c8736545a5149880c4a79871c7334d0a696c5b504429a4f772eaf9f11ff6f3f7e3cf5bbd79084173a768e4bf5409f2961d134ad5be4988eb88781186b770bd3e92145bfb564973ea678d6be17edc7}
\pessHexLine{f5f4cbf5c7eb73e251c35169994990427f55b5423acd5b64e02242a5152a92d69dc8f82c5caa21975c0e467c3b1e5d5bbffdb83eb41355536e72ecaa19f135d0ceb5c867f83cecaeae36c6a2b1fef1fa3760019027916caca771f3be1bebe74fdfb4cb760a012ce1596d2c6712e35daea04a599891c9a2f53461227cc13e194c64d2e11cc8247a97fa2d5ebb0e799e4cbe807f34262907766809965f6d646f84}
\pessHexLine{428444b8ed1182478386bb422ed66c5fa38f8a058ba075f2f9b5a4753d70c3e883beb6e84a1582d54a5b3170a03eb113d116581d0f06145d8a326f1c053c42471e9352e9f507790ef1bb8fedc3f8e13cdeed461066c519558bc297690f315b731cc9d7acbd96f6c4402e95b8aaf082372bcd7af8c50b88ecf62896d2e22fef4f4d596554ee85f45b2beb8f61020318ae67bd1d952be4e49c159a8bded3ff622c}
\pessHexLine{da416dcfbc45584abdf3f62e06f34551798889c6b2f1197a83d2aa6847d716ea1c1ee0b11554529f25bc044930ac80bef76ecbed30c7c5ed45cde4bf8d01ede33133e7d7628fc881e3d553e855f4e2ec4b7bdc541f500833c83036a67faa73aff281eb587ffab793d4e34cd66adf6e743b95002abacb4dbb459b37c1bfb477ed1446c1eee7f88a88230b4334fd763edd8ef6e7a7bf5f3c97febb3904e63ba3e0}
\pessHexLine{8621e528dea60fb518efcd5cd49858843a4ad406c6db242facf37c354ceeddf954cf2a43a71660ee2645c93c821afae4f6a015db0ad26fa31fb9477c96ad1777ae89f31f0eca7dc2a32bc43b1febd7a3c68bdb68bad33c67fc7c7388bfb8b1c55730631fe44ca7277c24cb1c88720a0eb8dd60d2e21029bfb706bfc4bb28cd566942db33a3366504e0d2e15794d60caac61d2f21bd61089da5bf4ba4aad1995f}
\pessHexLine{851b8f1b81dbd1aef08d984b85f9e3812574b62aa2bf2aca2882862e3e4a23278a33873c5cd1071440447d80b5db4c7914e86271281b08fec6670b91e282d890f84c886e67d57e913f5591a118aa8bb586431f23a247039d610cee7630c25c5564bfcbee0c6a2a13621d8de8660e6921685c3078d5a6d663fbd591addce2aa31fb2decb67d70f9d5c6edafe25a2709888cb030967e5e0bdc1e6d7245402cd14d}
\pessHexLine{e57641776951295312c00f5a3673543d1888a7bd3a0cf63f9f88f002ce70f8a9d58d9c7d6a985706743df5a63c36ab0ce1e03f9ac55e92a55a65870cd2c4e949f0f7d5b3f5cf767b175d2519b0a9d25e306f530ed226eeabe98b9bd037b6cd2b45f159553f77dce06f8f6e97588bea32c7b8f7c33ccb61fff3ec99c3f9f96ece605d391807c43f07f769c450396dea2a230285c2b8423b085ff5635839973e1f}
\pessHexLine{3cd4ef3f8ca78b6e8bb11cf953584ffc0ae998aee5855079a809a50ea1deb4b597fba2eb612142d3047604fe11d9a9fd41b87f5ccc5e70b09cc66133b2f54c6e8bebac186be40e965e42c4e48efb42b402a698a015ec3578a1e1cb606e063b18d849ec555f0cc34c87ad78d49f6a152224c169c4c6ec4411c4ed12fe62c2f8a160ddb9194312faddafd5fd43a9ea6a92c436ecc4f4e27dd9a8acea89866067d1}
\pessHexLine{42a48f5e0918a96d50c1e2b0c3d589980c6df68cd4fb753fccf5ba88a1d9528fe3854853531efa6ea90f3c7255ca04c8f490b4af6855e678f495c4c4811a07b2258ffbd12eaabe488876bc685747d37d6fa5f92ae6ba288a20a6c3684f45832ec94d9de978f051b69d564bcef743fdfe1fed34cfbb54ad9cc5617db112e6717f3952c4f19adb77a5043d3962120c5f32f353c8bb2a380c51f907dfea0fedc777}
\pessHexLine{efcfea3439893bce5a558d69b3f13e21ef9c426da25f35053b543ea653fea24384d386c3d7051b06fb2a483b05bbec0d13a312d84a43454ae908c9c8d499a5eab06e4c0ac632c2174b3c1675741545cc4fd90179f765fbfd58df9e5b1bb2967857ed57465826413a5486981b27e157a579cae440998f666f953646839b2a289deee9d536b453a8eb4622643a1095492a0933d431a69dcadd1133848ace5e0fa1}
\pessHexLine{69750ae08fa5b7a6848bfb348e2b4a5bede642fcb3eaf559d9a32050229698e95ca0537138a50f150b2390d147ce7488541c1150e3208965f1fd3a05bc5b29af2e0cae14afc2705850575a5be838996294b055b00e6bc2611122c75f2f31e146be1224152dc6d7d7b980dddd6b4b4250fdddfce5c5aca09f1e54a48da3a486daeb6e538f35b0dbb0ca83b8666a4db0e2336d58a6ead9b74fcabd0847dc0974d5}
\pessHexLine{75497785c5cfb4873edb6e2c8fca7514a3655a71718e345de58c6b2786eb049ef505b712a209afd3c5cf91aeb6535bccbc28a355a130c1c0141055b189335908ab0004552971b2bb3b1642e220538c3134a5fc941f057a319ea5e5439c2c7c0263134ef10edd02bc60f2ce0cec61c5ace251a817ce063403e94b41f87bb447012febbee32e9e2e40150f27e2ab82d49a1688177aee4a0aca16a1c42e5e5ec8f3}
\pessHexLine{4e28270a93a643ad38cd7e3bda75cb63510a140d0ea6d3e3608c9e6ed7c37aa221728ca54040dc79bb1ccca2b77c2ae157d51924db5f6d72fe1ce9df7f39771d0afaeb6539ce0a021712a6a8043b4471976b0e57b7885279ada881695f6d662a22bf81cad849c6e914e7fb7764871739423b06bd9543666215b49436255f1bc70ac02ae78934d06662b5e34c285d7b2f2c6de0363acd60af05e2acee657b2af6}
\pessHexLine{1c621429b1ec4cd8346b66235e476b9e71cc54065330eb10e4f4dd4174a22af638ee9bfdad402fb066815f27bd2488c744a10442e59fbb7de20a6d1df8ac17a654393143374ad51a3369b75f9daffcebc736d7d3de5f4b3c4d51ac1e2d03588e4d289b0c172bb3184edf804bb81693d078534d57729d878d14c7aeebd559c7bf7efce5c340f0e72aed7504fd553216e35c3e639e2688d5f60859884f4c34ac09}
\pessHexLine{1bd906fb1766a995ee36076c633399f84aa8ff78f7613efdfd9bf6d34f48d35f0f5662c6985182144d12e716c9809e0d6507660bc9e24b9fc98d3649775a8a73d7dd82087e19a3b907f1fed8deefbfae338499c5aa1225fc114db279aaeeb6a40aa2dde5a2fe62898438a10de521155beb3c46e4fa1e4b14e524eb723bde7f9d4fa8a770a5b8695ffa7dbdca6d1e5c33b61d8352be085467e40fb96b41442d1e}
\pessHexLine{f4a0ea6131ab0aa9f2fc20daf515b1b6adfe3b4f3bc3c4dd1881d4b9c524f561aab506d11033ab50a6d0d2146d6c550578186a8a52ca836847313e917c3d8c52ad708a48604369964ea6b5990fca7443ab6e7891571f850492f019325bdc7ca90aa8483e08f6dd7a7f292543032dbd9f20b264795796e92dbcbf98948b5c8fa20d64b40dc1ed8e6921ccc6bde0aed0dc8378e8009d3d58ebee5cc44e2df118ad}
\pessHexLine{d296151d5032b285fe1b8b5ba70a240394c141c73ace0576b8b9584b0f825d696b0efa955497851c44ddfcdee37956b183dab56caa006812164416da61d7beb2a39bb2c16373eb0fa37d3c93fd5119eced48ff2a9aca0743d3422f5a8b87bd8917b8d7e6aa5e6cc914a18e1d19e4128ad4f25daf2a635c44d36ebbd69ed74eada9c5c39445091924a38d3152503261b64c615ac8c7f572cf82f3394cbc3e1a74}
\pessHexLine{e675d58f8b883fbc3b8f332fd1918ef2b208573534a3440ee694b894d81103c91810258fb6441ea1d3a7638da9910264efedf0a71fd1cffb7a1e54b4d0d60ec754d5a17b2508adb4e273c8dc1015812bdabfa9760d43be8d4a3a98c0176f46ba19e87a76650dd41b3dd32f1e922fc21d327b4bcb7c63c213b2d0ad88c4c82b6362ae12ea31901737cbb777f5b56dba30b57ea468085d510266cc9070948f3481}
\pessHexLine{f0920a89f671c0b5a931766f8235555c30c55e4631e5f6327cb6b238f1e3a40535b5a044b0e8d7aca235336b4d70a714a86802dd2a42762e6e9047f71e17e5c20d6c5cafceb65f04ba3afe54bd452952207403dbb9752c1bc0a8e715c436d145df18b7dd48bd553175cb75e40c030dc27ebba45d25fbaedaa42ca02fae0c50139a3a49c046e8d3e1772fd2afb45c71a36d223cd4e82abc91c5ce72c14dfa669c}
\pessHexLine{ebeb0b0632f4bdb11361e440f8024356e58520042aeae5054168a2565d1536f4aa75ac3c9294dee778f55af739d00b1425cc9931d72d6561b5c41ddd523d1417c22746a4e5f9a7f68237ae454542a4428515119a68dced3cf872ee65d40383f9344ce1b4340b3421a3536da92c7ee64eba439903991e639b9e53494cd12935b72be5b35ee3b5fe8665f4d831c42c9424cead1f14fd1057508eadc62fca55c097}
\pessHexLine{59dc0e632d4e5d6b5b4bbf0c2738b71fec0089a7265f1ab504c40367e2d8c933a8d445442af38b4e75a6d5cd68d1402a952b7233b5cd22a28e33dd5e12d7bd8d9513d58d84c7e01ca48b0820f83ab416826a4412a6b3c887383f02f083613f014aa5f62cee976fbfbeffd5de1fda062709567acc1cea3f7a1b533b596bb12331e305ded0db8cfbb85fd71adc2bd010432f4809f87ba88cfc9a8faec6924e3758}
\pessHexLine{9d84da853f95c00541a7726b36026301c9534b8389e3fcd9e1f62528989bc9abd20402774d573fffd79bcc93e0955f066d7f0156de97573115ef6156544b98e1a4ae9426b4227e979912ea9d7e65bdd730d055fc12e07fac8f1fd6fbefd64fefdb3fbf79ff74914bd1da45250bb7b568d98e8ca4a1b42b78d7196af138408edd732c9573112d0291ff68c5ced3d731aeaf67f6570f81d76ab569a902f822f654}
\pessHexLine{28d12a09f3988bd5e6a137edc842c7a078deb4ca70fe59dc210ff125c0b7bffffefb6f3f3e3deddfbc22f483445eef224e41ac15314ced4791286d032d9b86f71b05a16f84ac62c312aed327a4355c180fda2f83fce15d3f9b4471592c803fa3eb6974846157ca65d068ac72ac6c80b94fc25ac8d772a8f77109a6ff8a83be66c6cb009fbffad7f7143046565ab662b605e1a2863582d8723142a93d728f2ce2}
\pessHexLine{978d8f5a5e34bc0f1aaa01ccaadebfc2c65f7efaf9d3c7d57efc0da17ef3db3ffdeb2b7e915b3fe2387248d1dbbef57d445af9f0a2ca79ee8d5fb143af5888a08a6777fd25bba68b6d8b55f79bb1ae0b5a50bd1db90864e8d36b5365a6b88f9b0c5aa385598df2ce6856201fdaab8d841da7b69f6a50ff7a8c7d15e78b7adf6b33f95c01d9a03aace76bc632342374aa6c622a4f325dca34e022e75f383b0c0b}
\pessHexLine{13cc29bc6f7b3bc9e95e85e428fbd32f73e1a0713ef7d0ae51c156711668b48ccca8a2287131b327b8df99557285b6e930ad17701d5a3d8271c57189d5bf6ad25d853b7cfd9e2bc19f3ea8fc9cf6538d88222e46acb06e45bb44750cf021241a7063179e0ccdb2089538055db2118846be5f69d0cfd723feeedd873ffeb37f7c377fd794af3fcc33a3572515f4f64c0d38bc2af481d0ba35a26e87646cedd889}
\pessHexLine{8398691a604ad02787fba1f55f7538ef877bd932656914c6755669c717ac2785229898700dff446188acbf52167711fd35bd64f442d7860d98b4ed83b82f030686d76b1b5435d7303d52912d49a5702655246547efaac26eebfb544def15956601cda8b77ab2d3b911f04a005dd514c6279c5359973efbda11a9b0100c5aaa96cd2d73dc2072ddd708c26635f74a4ee042ed66b42f934acf9def5fd7694694a4}
\pessHexLine{0f2c663aa76e414f13ab009012baca6b5319331b2c064b15d4a8c700514f5c9799afcd3e2fe2d1eb73dd65dffb3aba8996feafe047a2d29bbd785574cb1bbdbec09d81309f32be3688b6e9daaaedc91f76c77bdd0d76562c2eb5e871c4aff5c10a9a0d0127d3246ccc60e06196d6548745ce0e3b4af4cbf41e54f10b032ab6dc0df4adde221ebfa7ad2718dbe87651126e4a9d784c33a3910a33cd3da566e95c}
\pessHexLine{30019da6c83c86302c6718e028ffb5e0df0ff77269162e2a94e45bcac379ba639396be552d0a531939e66145b60b2a4dca9a0c9ab770b4526af5e66d6e6f7995d02fd1aecefa711db0c291138162859ccaa9aa3d2d320bac2538117e470b153f34ee32e8c4c352c3d203f875fef22ae4d313010eabd6d3719072c9ca9c486a3560488e419e28d6e65832ee89e20372a8b664ba65b439f04f46bfa62fa654cafd}
\pessHexLine{602a12ef2ec6c8233d9d0e9d7576a05ed350e1f32e6b73382c6d044d5a552eeba85f976eed1233f60853e594ea8da2f44dfb881adb9975632a1d30cf2e8dcb12e7e87733453b79e0bf3c3c456e2ab33854644d13cb1a38e42a9856eb8d5df0cdfbf6f3e1b37d90fcf1e99b1f9ece66846637f141b2563c2a4354bee23e3e5821789e5c3fdcc4b92ddbc16fa3b45eb4d7d742c925953706fdf6e9e74f3f7d7cba}
\pessHexLine{b84b165f65f442590a69d7e61440f9d8a2024c23086503b149cff18975415452b549582fecb1b47ff2c3c84fc740e4d947b375dc649de5d0d5d3e62ab46a766e7ab5dc0969f79b7af85b0a582287287e5948aefaa65d24a43d0cf971fd2a99768e2a78a26d667120e8b8468406138f28a15b5166b3bb7e05a4cbca6e266ceebc19ef5151c4acf52d519f3ee89ffd322e3d090a6ee80bd77ba7cf86d0ac1d8b99}
\pessHexLine{a5120f7f94c30d413544804a99565b51c487053cb8d96ee60d71ffa57d6a27b12da5aeea6375c849762794ab9a88dfc36202bc71326c1296e6e223b42c0b073906b4b5639a75fd51bc7f0e9cacaeb579021a475980dd0c84871a6ee698c0320f65f5ec4bf57dd810f728093f81a2646b314d99056cff20e8bfac9fc7c7773ff15efffab17df8f9a773d3c514fa5509a1316a30b1a8ccd7b7df45cc47690f179f}
\pessHexLine{ceac5640b97d8e2a3ec7e8e931230673b20f627f990abb10896362598bf448a2be4c1f84db8e6db2125e84da2ac1436cb805ad343d17a192a8749c95c1567810f2f94ef0a5c50d6adaca7f227853cfcb2cd8062c162de0121c15cc2365c67cb66d3b211eee515b73caffa6ee4751dffde3c589bf80be82066b7600b78948a472cc462cc56db36c4100a12de4e10652989d61b198f539b8756efe41c86786fbea}
\pessHexLine{b6c1a00c3c63c88288fb1baa0dda662080b8bc10c316c151fad2eedd5a4ca21fa8c2304de4c37c53e417af589bb11ef79318ce60b142cd568a8f6346e4910c0d848ca7ba22d2a874289ea8b5ae72577009376f8afa72095797766a65201f5516e26ac3858dea4c112ecf61d21dcf31626fc168d7c2651b337a463b5905fd41d87ffb289877a174b3d18956726ff1904b8c28f15b93dc0aa9d375d6b59c268ec9}
\pessHexLine{75c68c50fe5e05fbc616f915c3e3780748b9ce125a382aaad922c01ee31aa2d92296a3616a17134e3e5a47b1e8af63a76a8fb82322fa0cab0771bf07615f7ecd15f0cf3c4459384437daa755efb925660a6c2f42d36e86c99d96122027367822f431baf68d290fe27d7f2cda5f3eb6f7af70f51843253908cc1d3e6210d881f6a19d6833a18fa627141a449846af60077cb09778bdaa6f0d3737ab7efcefde7d}
\pessHexLine{fafd8f7d5ddee4739368bcc098505eb4f41b0a44dac3ebcbd01dee5bb1b80f4ff1931654792d2769ca96e2b4784bdf88f7d5bffdf3c7fc5eebee34822c641469711b14e83eab75a2b0225a5cff45e4e196a819466e90422e250a222465259cece6c3a044bb1c2d44179f6b1de55465616d0761967eb4a8c6b494dd11e244813dcf3a192ac433163f48a6657da8b7cadb3340d29bfd9e1383d3b1845e5f9cc2d2}
\pessHexLine{757121acd4c051ffc623a31c1d9dca364bdbf7e856db4268e88bb543705c44addd8f0676ffac967b6a95e52662f7b5544218240c6db6103bbaecca0ada8bda875651e90d5129573955a242019b19e8fee0f99efe71f97ca68dd40caac96b33f76a3aa3901c8966e6b7c49a06c2d74a7e622bbb6a69a2428aba32562539dd8f76656d2062a9f55155934255d6d24b1284d6ba4fe2477abe41871faa96caa5ddd1}
\pessHexLine{838f733b09026fc1eeeec67ae570114e2a2e15d30c43e9dcd564521fdbd0008f6153b049d57426fa3186de78e4665029d78c1e44b0e7dd78275470d1c1d805072269954b7ffa2f6daa45f52aa5691ced347801b5b54766429f4b0f6d91a54754ba59a7eefed7837e199bbc627d79272d154462e0ff4e942ca0b08aa2a0b88c13b2547aef180a77ece8aaf80c53886beaf7d2eb1f77833e9f835cbab2e9c75bc4}
\pessHexLine{999a30dd3053ec27c5b02da64cd8d66cc1dd00a2340cefb8e054a80dae01a2678083fc8680afd0692c2eb8c3155c0d58d057df32fdbadaff1bb72fb1afedb46d92376657d30fdd2ac14b7f08c8bfe529af4e7b8a60747a961bb77a5dab5465cc725c3267155e9508327cc2d34f01328a407a4c4e9d76015ede8df8e5c4e7e52c6c5b8777c044a2d17313d70cad93620829612e96262ae33b97c35460ee51ed88}
\pessHexLine{aa2e90fcecf6be1b16179d670a78ae1e06c3ced587e889327ad5cfd1eb4d48132e667bb482a7a0fac8da3d6050c3544e885389a27164727f6f7ef7ee6f3f7cbad08cd74fcf2802d735196fd13637ca5d6ebbe491644c80d7812486d23c237aa10ca757ec4525844fc6fd5df2fc115fbe56557f84205b4408c48fcd919672046381010132eead8434f55e913c48b938a178216c1b277f69ee067d9e9d7b81028a}
\pessHexLine{57cd894d55594f80f8f7ee6edac8bc1693a5f8417871956d6cf78e96ba3673627ed7846294931ec63c1fabadadfcdcbcf639970f988464ef28c5c7b6d7df4148ad473ae4caca5c051561db9a36475dfe41327ffd684d086e72bc893f1cbdab1523a4e885040a378f62854aed46c07d6f04a42cba7baaddc19615967d501f1f1caf1d64bea6e9f4ed78bd009132f4ba7375a16e4163a63eb7164f2a8553953943}
\pessHexLine{188256aa79bd39f730f655363082f8251901105515819d2656bb191453dd5795512935cd2105a9f4aa622c5012d6e63021c58d89d8c37887c2c08913acdd8ac0b8321b77fb4b380057dda8bd980ac2248735c408d8d366a364acac905cc20e5b14e226a0fbb87ebd88398f11fa5c85f20d42c113ef17fdb53579a109d9105d16fe462d6ef68a30b9f009d243c8cf1a6d607b93451fa722bf7cf8a464f392f608}
\pessHexLine{d7e4c6a5b22aa37ef38123fad40bd5f2dd98e1eae505c13d3dfba685889b11da0593ad85ce47773be6efe7a9055078a968697406ce36371e06f719ce9804e910dc5552e9c532e48073583f0ed91dfe295a3ea701ae9761aeda92b71233b76d3ead1eabb8e1d802a75db851fbc2eb37100817898405e1d3226062fa12cdeb09e1d6681e057a952827a133846785fe72d50b135ed3efae344eff9d76023d28c7c4}
\pessHexLine{bf15e551120895c6ba1dfcd1bcdeeaa3a09f4d44bfc6c38e2a33f191f1d3551e5918e695b6504415744d2d3113b4f65256e847ff12e3d02a698c69de5997dfb68f57861f931b4c81dc2dc0291ec7ec3143b3337bec8eb0ac8b8d41b9d00547e2614d8905aed0aa31b444be21d6373f9c05b4a7aa81d3baefe8ecf7caf816fecfe9d8e7116bd6a267c2f228a970445c0e902ad53fa76576d93704fcfed3fa7abe}
\pessHexLine{9255dec4c42c639a74a2644c834136bece43164edbb98f2492ef36d550d5318bf747b4a1f52fce3bf19eedeb5e8c5d155a4ddc71fddcd0b774ae1d2e331830db859c018e423e19153f15ff344ac7308b1b186f8dbfb3e7be64e8979577635c3895333da7f3ca9542fe6367eb824853424741845f6052589c2f88e8b530e514a845d269aec731afc459f4c91825639d47bcd3b85f8df3b0b951a173d963d8e019}
\pessHexLine{19c956cb165f052d29159467cdcc9b6549896ccdb38bcb19f94f507f4d5939652c414f553ad5088153fd58cc56227a9b08364e21a6e299a4d3466dbc0b6cf6eec4d4f7fbed2f9f9e7e6c9f2ee04c4df5b9d91b9f464faf257de04dbcbb96310a20328af4db35508d0a5a514ae4c508e568038ffbf1c4847f3be7bb8bb600e45f0128ca94aa02cb7a2b6e162cad1555a9a5668170c1a7a63c1a8362c63a36ce78}
\pessHexLine{01805c737f18f17782e0a7bc0d5913060e25a21f98c3a46f1b1f56c1a4433e6589400efda9a5b545b48dc356dc185a9b7aeff961bc4b2eecf4b312adb299117c211b5c70cb1ecb8a8393da3637125cc56ced033f4483fb3062712a4fa2caf141b8a7af83be62dc56bfeece9d4995e069916e0133f22d56bc10f78ec6ce269424aa3cd3e46e04c57e6741e2e361a4dffef4d34533c03c7c9e551d54f87cca02bd}
\pessHexLine{5a022a724ad1d84e2ba1631de6187adcc830635da18a85a93179fd7ebc8b5d80af7288318ba6603a1c96a7ed206228e8f529f5b586303dbed63b8aae99dd266e7878a40978dfaeb59f431d970fa7a99cc3ac77e1cc8d0e5315a0e7f29f531a5cd6b74170260b6d730f4b5f19f661b41106fdf534f783fdcbbbbf9d7d2a12c3145a5c2c0c2bec60b1b89f0173f90879522d2cf8c60a700a1e31b38af47ca4511d}
\pessHexLine{69c5793fd88b3c8dacbb70322d6ee33015c81ed573dac4542476f3bd2e5c95763f2c47966891d87810d6500eb521dc0ff7e584f66ac799da55cd72c0bf9796663f19e96a290bd23b87c0276745faf92804737a39808743a42d0fbc61ee073d7cb42f651eec14db326dfac3bf6e99c23db9a7bb0b1dddea371378f930249d61ee2d88ab2dee19b4d6671e0f96cb97ea70f270f5568be018e2b479b9863f389a55}
\pessHexLine{2a7f95b67e2453321d31b475a944305636b98add88df3c78a9ffb120baa74e4695ea3dc681f2da008d19714ec17a80d3aee83b0f4e67a7d52723872a852ee19890f4974590e346b8e71bb8ab492edf8c7e5595ef2c88ac055ab11644ce412541e090610fcfd51fc3368bfef7c84583b06fb74eec74df8bf5dd9a57a013d32cb4ead7616288f8b1fe88c99aa998eb68a7abbae50e35d14eb18269e8f8e0788c98}
\pessHexLine{b633f7a3bd5ad39d5058c48e82e481e4f950ed160e133e4116a9169504867852b69c49886e0b8f9ad494cc8fc9a6d7433e4fc27f214467cfd7d1384bc26191fbe082d4e2d14424328be9aae5f4827ec4309451e7e2c6d81f0af902a208e8bf31de2be7148284151b26846dfb5e02886248fa897ab7ca25627ab897b510685b5172606cad6bd7766d411f6b7e63e06f7ff8e7718b716a63470e11edf831b742e1}
\pessHexLine{b96ee714a05141148ed08ee7dc50e9401c42dbb32afd6cad2bfc55a02f6f8c7b799c8f8aaceaf7d2efbd55236ca2d75b148f931e9b06884db0d877845b0b8619c5994eb209f4b444f796a0171987936d2a0e7e0479a363a965846e822a85f08b2006f8cd94a68d8ac817e2b45d4b4df5a319ebca9b025e96a99519d7b703c84973d87095cd816aef9acc06cc95bc100cccd08b3039ada1464790a00593566f09}
\pessHexLine{7903944e66d8260b075117a71fe94d33a2dc888ca11ba40a5d3d47d45dac5464513545d9a72867040c6bdf161a5bc893666a2802f9aa0e98d8a7aafd3303b3469ed92cb442db215f4165c1c75abf042319f48c2f2368f0b6903f2be19e8262845270e1718c1f8f22aaa644c759b0ca64457d0c1f52d515b14351631144419ba5af8a25aaf76f7acedf7f987f7dfafd095605f4ca266d3bc328b7762837a07bd2}
\pessHexLine{b11c8e291ae5068ff96a576ea6111bd714d1566174b3def45d5f514ac42fa634cedbc5da30da56069e78b92160ae9c551db77a9b9eddd655cad088688c2d93a9d39bdeef55177515456d0edf3f61027a580f430f5164fc35c39af4b5e114c951005ad2818313b786c8257dea6f7ad03f3c7dfc7b3bdd832d7e3cf287f4e0c58e3534933447299b408422b8a08533b594399713374dfa0537830d5865bf29e62f}
\pessHexLine{a7510af45a54114beb98cc0a6ce160a02c977b159db2e28c1bafdbf99ced95802b0eb073600bca21f55b029e0fdce8dbd6eb9b79d1e75bd1b34077b5f98554128e2165646d4cca0ea98eebb2e00ac2f7ab9bf2a634ff9777fff8749e1a388e0dc51b55c4ac1f2e0822603da5dfc2ed2a3812ccc887ceadf842d4e65d29c228531678092a476f89f96dfbd87e5c9fceebe73864c8990ca4329282516d56e56aa6}
\pessHexLine{2129ba0572bbe8318a91aa75a88809c9361cae7c55fa70e34d617fbdd7b848803e66fd242fd2ef458869f9113bd1c60949e53363367a38db30d62a7c87f49bde6d55312d4ad1cdbd2931806b5fee53713686f704c1448695523dbe5b6d60ab635bd253638fd48d495e4ccba9e4684b3351cedce5cc2ebc35f2bfa99e9e951605f48c05930b11c566a2ef8eb307abf08c241b2da160f13e14b1a02f53f4dd14fd}
\pessHexLine{ddfcdc20fbd6b02798ab2dd85aace938f9d60a0ae8aa88495847cb9b70839292ca99b2def23da08113374d9c7bd37c3fdfb4aabe5bfff7ba84a05dbb478039f788d05ee620696cec6944ed629c02637d7017227296cd0108056372e480a9630df796a8cfea02af7cdbb885749d8a2a37a868e56aeba484c09ad0b53efc644a7847bd6de11b8e27995fc3d77c44d53cf7e6d86784af4c8f2862d82a2d981f7222}
\pessHexLine{c03961a357ba0e2f5a2a682d7826d28e3f890a7010b10a20627d88372528d4344ff25388670668b5d0d1aef86e299d5b34ba0ceeba7995a3845bd7e9d4f4e203ca90dbebc518fd9d3705fcf8eeac238700a4157c10b1d4cf1651a7d740e90a23e9683b3d58aaa5a5e0d3c5f0691cb91c474e1df9e83b01cfc8fe98564fe370b747dd2fe9a1cc1c87960323d671e2f6d74a70515842bb7324c1dd8952af50a05f}
\pessHexLine{77c27cbe2cbf705a16e04cca7c26c4ac52190fd308c1dc9a18a2527ce1cbea6a37bc69551a6eb85d546e1afa7d66b89b824ee15ede8f69ff6128d6148a048fe34213235402d68659e2d5ca451c4e26da987ddac8a2ea5b8a8f0a8dc55bed82a7b8af08e6badde84210620e82942dac3546ec115bc65c82e24cfc74050910e6594d0cbe728decf54fa3a9e571c8b36962985d29676aa1705ad745ee079ed8762c}
\pessHexLine{fd23b399c356d16e55ff8a5034648e81d5ae62d6f4ea1f07fbfea7335301c8a2accab5621008489c590b6fa88e0ca5f3443b5714c4ce875436b7aecafc229f87b04feff7eaf56711936f9ede9d24023636a10111e7ae9fe3b43c12969773d3c52584d9b6104115f1daad2321247474dc9030c0a334efefc47b1eeebc0ce7191b6bb50bc57636f481eab002f62ac3ca77537549f524d0919de95038fc0dadab5b}
\pessHexLine{0c2df57be1fee387a7f7ebf294b01795a428c06c10abe08c30647dc6cd49a1fe688e9139f42e45f99d657aae1afd6b6ed15c5b6fedc08388708e7cd91e93e8f82988282c4601a05fc60d5c3da756cb62e4ac4ce78238e5408260b5889c65c4cbb4979bc4f64bb48bce86a1448c50852fbba908f5c30a188328b74dc85e3b9e265a969f30484b42464acda8e37094e86f728223d6a9e7fbe7b3dc020e3e78c133}
\pessHexLine{85ad0539b44a989b6798dd8ec00d47cd86298f84bab9f9ac48cc34b29fc6dd8bf8fa6c9970115a150b79e8dda64bf4104ce46ff4bb08530de7d8f5adec25a2abc7f562d39d13d8a5ffccf937477c65bc4c243d40d80424c6e47c6904d10ca1b61000aa5c4474cbf4e55ea20475163a8f4a16b60402cdc7a15fc9a3c219221c2ed2553d04cc33f7b9664727502e92a5bf23d088547811b8c410c093cb84b5a9d6}
\pessHexLine{353c8e79d568800da51eb48892cfa6bd56f14be30844e5c92cad49f4feb54d2ba036a90aefc3b6cddae89905c9f7023ef7545cb6e5021722570f7989a2f6a5ea2dbe87b15018b62483c27eec988285ae1c61b07b9f6e786bc57505f91ec5fb7efdd83e7c7a374e9f518090293a84881ba2dfd6e8517d6b480331df228e200e8777411094102541cc9d86f0bc47ba35a6f435e2652705e0e899d50cd76898e766}
\pessHexLine{312230ae8f36199be60a2da2e12690c3ad2b8a2b5c70e95769e346b46785c93f68b1bc3bcfd009b328d8c407b668551cee1b5cda7281ca750f371d689c4666604c03a65a6732dad0cb94742f96bedb7e7782faaae0116ff3902cf3e535090d57bafdc7ca88c4ea8dce4d1b25ba6e4281daaaddd1003122f9e7c63e7c6d0c408c21261738e9539ade3808d4a0d52ed2882a55a73596b18386c51e70b8a3d83d43}
\pessHexLine{10f968ad3c8ea43f7e8d86bfb2e0b47696f6b98a3667456320d3dae8b99fc2359ddeb76d66603652f02d60f06b03c740c93c8cc6127905d4e76a69061f9c898f4ab3a48098c17e6e63b465698cd1afc149b69d86bbde15b760cd16b4b0b7663bafc25eef3d9caef0445575e30aac8f25ba125de31e7ae22d78e885080770936485467b2eb5b1fb681cb975537d04bdd28de72033e9a76849a8d25a8869e09a13}
\pessHexLine{05a5aa52a12d3086f2f4611293133326ca7bae6791361bfbbd6ff86b93d6cb97aa1f312a870ba86d056eab272d7e5889217027ca3987b635adb14550bb5584e2d2a6476d63ab7a23eaf3aebb163a64a807a720f483136de7736f374ac5acbe5b4c3c3a1ecc195fe110b15b572a33680246ee74efc6fafd7fb5f7bf5c4e01315d4db740b09681661bbcc386ca573474fa21cba6fdc86f0524457d3308f114e714}
\pessHexLine{4eebec0600fdd7f5f4e3faf4f1dd7825a2704944b759253e6d01167d312d54474f2463b4cb610b2d9831cc61a6d3a270e85acbef12c52d6e356ffcb1fdfcc35f14f4c3d9605a98bd6beb62995094bfe8330315098f2ee32836067394882a7456125311322a3fda0b66e77c6b66f673757fedd663a8a4b85269a467105c4fa5e59a193ee92a6f7a91dc0360cb0cda37d8d637447cf710955139310f025e627966}
\pessHexLine{d18cbe4863b2ba28596f7d91d4e140caf90248daf2da27b9d96d51ba15ae0a414814df29edbe702fd8d7c1b117cf88fbe272fa1ace0a8c3d7727760c73a315442b45df531b7373f814a3ea6fc34802d949af5ae86f0dcc3e877d259f2d3286eaa69f09a39ea95485ed8df84309dcbba2d523e482d3c12a63e993d28714171d86fb561bf117c4f29fbf68bd9cfd978a1638da329c725b2231af248c10d0c7ccd9}
\pessHexLine{b8e2b411f5a84bd5b570648c349d327814cda9b7ce16ff243cf5fe85c823274745d44a1441394d3f87637cad0ba489c41c9c16ff62dd3b0f1b9ac2f3dc8f85ac72114f566557a19e953d7e3d9a385dad7a6768bf5cdc17d0096299622eaaa591691eae362cd5d708e427c3191bb2aaca2abee97d98bbe1e8627aa9f9c8e4bd58a5f2717103cff684d0a9c89090a7a85ed0fe73c7093c4e9e87f5dc445d58f95c}
\pessHexLine{4bf85666f9326d7777966054bd58aca684ea1b166bdccff31ae9e0a39f519b5ec11ad35a36db82ea085dbed92c5acbccfdd0aff42f466b0c9ee0a8ecd14c3b9241740a8fe76ad08413a56a0501a0ad6f375c1aaac2469cb8512a6fcd523e073ce8e72b93049b59c582ddacd890d68d98e7425fb0e9d5468126e51496950f9c538be520352c58dc9855defbeeebfd97a71fcf0d85aae4b5f6ecbdc0fb6ef808a8}
\pessHexLine{f888ab4425692d1e55be69846db4481d3a5bb8a36a7d55ecbb050d6e5d633c8742f6f97c40c8703d6eea62ed3b456561e4fcb48896209298b3ebb533a730947ebcfef172712b7f33eb4c798afe5eac6785986785d28b549ad0923c145599b3d3cb11ba8c535fca19fda9580b1d3362db226700102519344a397b1ec59e5c5f5f0b7a84fbddd33fae450ee839865e0af4460eb198d3304ad24a0bd98b76259199}
\pessHexLine{a954e30b6d38a8f40f6ee998d61038bdfb9c5f66fad6c999acebe76d4c465410691ae4f25904afe1b98a49b1409237d129cf398e61593fce08c07a6c986f5c5efc596ff350697ca5af1ddbc149477d69ade6aef53e69d9afed30aa1f183e477c6f232e7702f262df2ef675a801d77c838ea180b39e4dec8ed7796a0e3328fc7524bb954af045e606dce20562452af454567f23ace149e90ec5a63a0e533841f2}
\pessHexLine{5b1ff02fda0437342a50f241220fe5011a750f05ddd619c6589621bdfd8c85f5fe0e01733347e7ce6272bf996f91bfbf0044bf6bf3e4a711d9b7ca9e1e65b5c1852f9dba4b0f896cb2d95c503b903eed36ca6868ff61edd5997adebd3e0a7468479c3045117ba8da5e78648d9cc4cb44960b88650b3408e5ebfd8d3df154582b1bef558eb289283bf47923a97cb1e279fac74b0febc0c567b355d00c3d13e56a}
\pessHexLine{6175d5255c8030e9f1fa647d048eb02d620e4ab468f7d2ab2d4ab5ee06fc324b731db4baba44b630af75bb08ae70c4a9cd4fd7306c622674d84b990dc3e28c3f84b565cc3ac7f23747787fb529397a96bf7f7aff5fa76aaff556547d91118a0ae9941a45f8686c855a3a4138245fb54c5c9ec1d024b6384e2e7b1c429937ce7c9e13dab398ca2b48ad644495852656cf4807d221a21787687a5acae82567e6cd}
\pessHexLine{54a7f4f5840a319dd6f788a817d75b97b3e798af5c930e7fe81761d6c9519220aebeec3151ebac535587d75b54d89c4f6d4f4bd1b0ccd544ae4b86bd17f48becc8f9e4b06dc1503c33550d542b3c36dd81f96cd50b11075f7ceaa268483535862176e6504489ae9b4371fa0df15e1ac179ccc5c9de965c2ca2b704d5e6616086d62716cca80dc5e16317660c4dc82771312cb41a6f1da67d897912fe38fb9f72}
\pessHexLine{4156d8d3b0166d750a9228bbea10d3346341cb94436ba30f8f52cdc549cd352249fe28e2cbc5c316509614feb49bb610b39d1969b616c216bf5181a78f789b3e38a49db8272111e9f36a88b93f7cc657008dc0611061d0872ccb23bda592a73f516eed78e8dabceb8a5ddf54af564b864bbca96f885b33d7d08f225e96fc8ec49cca84f092f69ffe77077d4f3d1fcd9bc1a19fc8b5478a5d48a046fe89f220fe}
\pessHexLine{024a88da968fa25d3badd6a5e4a23723c042f33c22d07532ad609b9f46957d1cb740e850306db3ec4e6ca38ead5b1ce66eb88b8ec39fcf239853d91c835863b95911e04698963e4d845a10dd1cdce519e453d2dcbc641ccbfbe802c77717cd1fdeb7bffdb5fded72a2561b0f7ed4703a5f09d1f020b65d538658230a8dc7ce62966e68536edc6b7d5aeed05bdd3edddd8b7f1475f9f1a2b7460c5b28ad0e6d69}
\pessHexLine{33516ade42d70887bb43c929d52974cdb54e51ae0dc9631abcf5f92638b9df4d347ffa30d73fae6786a2f658456e220ca65732e2eb4d79d5a3b729a2c42582a0b0d523ba436556ff5b50e9f5a26d268dfb010f1ef5721b72fc51960845715edc2233b833c45250aecc78890aa53164d218788f7dd4bca1187dd2e099e7dda0cf60f1d920efb46c96a0a9d797294a3a4c4661823682de98d8a99bb4b9ad905315}
\pessHexLine{300922508225a2045b384fbfa100dd2d0c700e7921f5430ba6f871e07285bbc0824c5242a8d05514267131da451f7075baa513af19c560addccd94c31bc25d2845ebe70d7b0c3b4d5a973df6c93ee29c2b50139b55d2c48e6c36330af8d80a69242cbfe87f2fde3f8ef7f22b4e84947b541a095a0b4aac2af81cad3d0ba60805e8f1957e94da1afc7ea2786850f34457a3dedffd5f44605ea4530b5340858a93}
\pessHexLine{51e10ba17e4ea0ab0a7e8dfa802d92dc943d856a5aac4226236c85b49dd99b7d2fe6330e7fa5eb97514b311abdb0bc10bdb708f6ab06f7bab54b0cb3cb736b412fd1e3d4ad709dd696e5a2314efdf171cc6b454ad55454423928a51994d314e5835918c5d2ba7abe491c61ba805525a6a34d69210c5a76872bfe71c457b88df7690a41043dddc29c12bdf9ca1c5ae95abe68e1e6ddfce8dca4d38b952a2624da}
\pessHexLine{232ae0b199c731bfff74319fec2d6a485a0f8b736e417c6dc743c6462f167ddf5c9a0b88d82a64b4e25ca2005168bdc6438ce55ebcff8902c4bbf1d2ee9943735f0f751784e4bc20e22ead2bcd71079a73d1875edb8de325d496c4601b731cca80c20df32d312fc71a169a5b7865aa080deb27ce013bd0153a49eaa9e9594bc31307b94d0e0294df3abd92a1b59bd278cf118f32f5afe7777aa8f07260236058}
\pessHexLine{119116359d49d956b447f4bfec9a2d3abb0d14077d8bcc6c723a25f2eacddd52f56b27c419a6aac25944e311c3441c45384de0709471c8f87486d2baf055e864ba2d960aef46532046e11ef386782f8e3450dbd77a6c950b4e3c4eb6170e17014017409916ef1a253b508812b7c775463559e19408d71b025e36c1fb2e0a9c9529f53d1c60a62606866b8edd352d13418da47cdb930ad38a7463d2b440370b7f}
\pessHexLine{1eee02c6e7bbe5efd67e7fd53fa71281eca5a84dd467d36f5e90f1ceca3e852ea48511a81854b20d20c9bd8900ca34683751dfee26b92f07372fd35c37887494adf7d53dc6ccdaddae0c06fc2c079a6da1945d18f8d945e05ceb470c7e1c8e6c02e6f92d512fbfe6e10281ef228624da9b857b0cabbf9b30a44d2acca8e997447173f802156541dcd11987a8f759d573c44b991b8e7d7a082ea2278195ac72c1}
\pessHexLine{26696e2ff0ab071761d6ab8e1ec13233971eb06b193bfd2708f9b787f15e211caa74284f5b25104e80760ad915fc43e7325a2922fd46788721b9824d64a62ad743e05ce5a3dead1dff7b7d7c7a6df5047ef2d1fc1c9c5e1663287aa86ea722b8e4846e8423d79e7316ce211102ecd94dc0e5b237538e40637bffeeff5df3d75bb0afa583834c1523957b842c9c77c721e93edc8177c018ae089e1aedc5a6044c}
\pessHexLine{4f36c53930984676bf11f139a11ecacd57e754989795898cd6aaf8cd0cc49e6a47c25571b5594037ad1a54e0369a532828ead995e50fafb0c701cf5a1645945b58bfcd42c350415330a4045fe464da887a3320dd7368b415288f070ca923be152195fbb17ed525b9c8abda0689b149534110dd692188b705329ee8558942ecb82db22755f5cd5419131b1886618234fdfd98dfbc7ff7d34fe7c3696eacf5530a}
\pessHexLine{f730fa2a8c6e19653a23c2d619453773d69ec563a7c7866a53120726a0ced1f351ef47fbaa18f6b56cf8436a76f2bb6f0c049ae2599c0306fd7a2abde401f465026e61550b45094fbcce7b5a4ad3dd80fff6d312f69f572b46654f3fbbd530b93a15632a3e8a8b071ae8e858520eb5bd80766c0a64248b895a879d144e40ef86fceee9e9743f4bfbcc8e341e993105cff0a66c62a999f1ee2252d0a9472d1ac4}
\pessHexLine{6cf4cc4eafda1e8dee623e8a7f37d44bd535fdf42098af3768b612b2b8b152a46061ef7856a9547162651d8751dc7b8da9d5d968eb436db3dc9ad3fc35dc51135fa2458131048b714ad4dbb187e712a28c5a864290d10d6d0127e4a37f883ea32856c67d0bb9a22848747f077eaf3f9ccd55f4b968a94a897b61c31054d1d211d6e9242fe5f3a2d72d9625ace80f4971ad9e1614bb93101e3ce17ffed23e2ebe}
\pessHexLine{e0e9b8b83252b7e8b64a69f0da94b48db6f88a85411a65740ee394e570a9cf0e0b39d4ae122713f541bc4f4f17266883bb899023376ca66903687fa3001bba084e1ac12bb752a504ddc4cb3129a0594914b5301b526fe4ce43d2a2bd3fe6a42f47e955ac4b34ad29ef6f95a3c3a4762685ab5ee52fc0201d1e2cceadd51839cf16d7dc29a437f59fdea881479f33cd0aa78b3cb43a55b8936718df66e64f4d76}
\pessHexLine{2a4011b3b8a2d290f81fecc885ebb532521004d868ade9853f8873e9489fa268583153fc6f7151d0ab1037c2be6ee315af42ae2f13455b82f8cd7042abda6914c19e66bda5b7f06bac3fbf3ba7e672b4d3fb893785abfa127a16ba58f4674344d809d793a14d5b2a3674e89b597ac77175ebf1d68358dfbf5b275907da32b51a273767f822a9727b6d6c63e750a18b7ab15b9bce28eb5b5417010d2840883672}
\pessHexLine{0670abf3e2db8f4ffa2fdfbd67524ff9f9c3a78f4fef4fb7082e0ae8093b2313d16cecaa2e2ab77a9dda5f0cc774a47371943082620d81c5c6b5c63a86766e24ca7fffa57df8f4cb8f17de19179f50003bef3810a8492c0d470ac9a3f1aa51e26b5a8ef83bb481ba049a798c7f156ef2ac3df9d4df0a7b116ce1ed8bc0616a34c323f1a1951a85a7b50613026055dbac0d444e1a7aed65e4c19b10d1cdeed630}
\pessHexLine{c3d760ff6be14575f97cadb7d0fbdaa9aba03981328b63ad11015652511ac6913c7306b650991ea90b028af22b1b34d42cee873c6ca169f3ba6832a94e6919018c7c4c64c4c3fe7456bdbdd5470e73614899fad24a72821b154b118b0576b7021ce67ec8939fc6d7e3e0dd22b66ac829b9a09d6fd157a6d99feb11ae2e389d2816112bab32c530c0a1e2419f9bbbd551768ef8428b41ab23e2a5146d4b83d134}
\pessHexLine{8189c25d0c326b4c162cce10e94918a2df2a8fda865565cf98ad7f77b5c721ffe3e9e3fff3f3056d6142426906be55042b2842c393c7f58cdec616e63029263a67202cca3b03132d5af6c3c8f3c1b7fce9a78f4fff78f7e3ab2d7b0209870a725bf3b808aa1b4331aebb5617e2c492d6547ae8f238164ed40631da1e11e3d835efef9243c0f6fa93a25d23741405ca76a2c222b0a42dd7448bc5c3bd72e1668e}
\pessHexLine{b96126ed908e9d6e646e03b6be6eb8ff49bf797aaf2474e8747ea43ff8c385937a11776f4e5fb2a21a10b073661446d56f8f96045745d59465115c1a183ea3a012033e2a6918b71e443eeec0aeccdb39a74cf559f7270a2faaf631dea112d9c904db8a6473472dea1f58db8a2de22f8a979b20dc2d19cbcb902f1aa65c4db4aa6ac16a130856ede0f331ed28ee4d4fa2fe1ab766a575ad6b1ade057b907ed616}
\pessHexLine{1567ab7763fefee3c7a7d36d6da15157f96c2bfd6c1ce953cf85c39accf9bb6a30fe377ab1662a330a6591339c7815d66c29de5fb7cf7dd02f97ecb37190085f44b564d249d0014ecaf063c7431186633ff1c616c4adbcd16f48f7422b7a2df316c7ff1cf47303e867bdce1fcf1ca352bc4ae5dc702a5015c94e4d7bc52c33f45e91055e30bb3d97d7fb9c469cc66e66078573faad698fcf715f5cdb086eac2a}
\pessHexLine{fc2144368258988f45957bce2d8428ac66f51bc4928455fd6c590b5b803f5b8b3a39d4e716a3f91cedf3b9f4c5b7f4cca8604e420b0af232d50ca6c78447b9b95512c8ebf8aa344d0fed5ebba1792b4dc624e6fd65f345fff4d7fd792a6368761447c9c2ca39a35c755c87290f8bd4b94dffae13b9b1868b419c435575166240d6dcba3fbd0ccb67bc7c581bb4ffec42447a8aeca0e4bcb2e78edce8f969e5d7}
\pessHexLine{2f236a834b0692d2b4e628ede272240411ee57b2e7b394d796d02a22be6809d5ca618d523b57c07de9ff8b1b2a2ff45df75a628c23e84364a57c2c32c75e9c6a94fe86b0fffe87bf9e947bb7417b7c6991eaa18ac56d507946088f16513b7b390e191dda73887cd9dcc8525872eadf8b6f08f7fd0feff65910ca8ac8f835e36c454c3b0f6110a4c33a466f2ad54c5b044ec956e4deaf1bad321172556dc755d2}
\pessHexLine{fd80cf74e7b5ee98bc953c91b6ab1bcf47812dfa188545a2c786951b5b7ae81d126d4b0548bf8b159499ad1dea86fe2d713f67dbaf31adcbda01c34e7a8a6988ebaad6342d0aa288512949889656d1c994a8afcd39265c23ed40511cec2d319ff7e9a9e7af1da62d5c81891dac5096895029cbe5201a295915258884293598c5b45ed72eb1fa35c4e1c39b1ef3ba9a344665194e5054fd6427d08a4b1f26c641}
\pessHexLine{59dcf5440b38b792855edcb4f231c5c384db6193f0a6982f1a47689cd4abac1903ea311936b35c80d3c5b910f6566543add3303a0414b58ea31e61fc822fd79b825e5eabcced0c1208415f8d6108edf79cfce6fa53c544a94159600c3a630d3644383916dce47329b89ddd5fbae837bd26fecce68fd8af07371184d3f650ce17dc734388cb4551302c16b572b1636f428483a997a05a5dc67a80358fcb9ceb43}
\pessHexLine{2b25daaeffd6361c10b54db4f3b087c3e94f8812ac97385931684f6f3c3295906a4dd60938b9711feea1cad0aecc53548299dc4bf4f57b2d9d8db257dc8919346cc55213d75575d1c3382544119319f18a2fc1a36a98ef063ce73a83cc70513edf0798c24a682a584df81a47bcfe983dd1ea546d3eb8e85c4c14321ca3ccf700427ff7f4e9782c4cd45eda190ac4299de943fa46830c1d5c79e803a2f015b458}
\pessHexLine{b216151e78da88bb73eec1e178c5285b3874eef5a6d0afb4ade170ef7d15a04c459cda76154b473fb3c010fc93fec4aa0525a229b629a2522b4e812a6b0214ed7ec13ef2fa357417b1d536108a55ae4d5aae48ebe15d38381a5786e78e6a8685c187aa640d7c102899f2123e9cf73fe6f37ebc0e5903aa2b9ec677fddad6141a4643015809d80af6846346d2751ce4405b42485dff18bd257c78ee87e4faf82f}
\pessHexLine{97370f4a37bb695f7a6e6b5d340da5c62c92c576713e61e8ac97a0fc14f5861d2db98d7e929869828cf7f3dde75699ab9ec7aca55f0d07d41c66da94b667b0b66fcc91b16f649e3eaa980dd5f1a07c8e5415bb4548afdee4254c2a7f31497975105499ac2b67162ee92a99dd8ac01bc338a83f86eeb63e9c6949080275ccd63102a68b0007d4e16f477df6fa3d753ad2e750380989534562cdac8aafb71a2aaa}
\pessHexLine{f32a12b12a7b2397348eee000e2a9bfe45be6fbcb56a9e65499e07545e8a4d7375e34cd3d2c196642e7c28163a8298c060319ef011f282affaf784b81673c37afb3e200c31eaad9887ecd63155f17e7ded3daeb41e392bcea81d1657637e1d0e8dbb75268366fc1e2a0fda1c3d1f51613d779d7c805b33a7dfb5bf1fc7052f3e9c40c7c0a614f94b550f819f9e069754334fad235f948f3caddc19dda2a55f48}
\pessHexLine{5f507b24a312eff7cd68dffca0ec3d3ead8f2f228e950a77aafbf033ef09371d1a0c95e184e71233aea12ddae36c16815dcdd20d1c542685b0e3ba1df1eb55cec5d956328e396081f0ad6d1707a7b811a160ad1d8138e1728e417023169aa3073be9cd468723b43ef57a53c0170f69f52c8b41b1526a6014b434e4ee04ea02473c0b3dc2dc399599463484ce0eabc5b46d567d4ee966cc5f6f37af23267d1f7c}
\pessHexLine{824480904356f6480a52b95989ed6043da1c1699aa8ef6a7d62d8aaa74ca19edc65bf7808af80c1bafc36530e0164c9cdad456ab5274c3052537d17ec7e964c58bb93a1a9febe4d46957865155a618398f0fc2bdbc470a1c645755c7dc9380eb146117750d8de95dc874db83ceed2db4e39400ba8987e506ed95995e969b013f23b8d3ed1fa92239044377374c4f249aa76bc74acb1981d759fbf09cc8566ead}
\pessHexLine{ac41a2a779daf2637b18e8eafe16911f9313004c1809157db78ae50a7536bd3544f64243f2bde951b7968ff283d36f870ebb0b663d0a7785d9946f550145566b61ea59354ec1cad1ff939df73b5744c3a32a65e8c9672d10ebb770d5e090248c874ff7da7d6a674444107873f4c0a5b860715b7c4d644a8c309a1e56bc52692525554995440c3903677baddf3230fe1af37a6deaa7aac42bcd8c158d433daf4c}
\pessHexLine{01d0423b37c398e2bee8d9e0b2a0989bee8a4e532b1ae27ab1e666bc17bb9c63aa068bd05b540ae6a0718d9990c312a499ca3936a11a195194ea46c451182619ed3bced46fbf4c4aec9f9ffe7e69bda6cdd5f5e35c2efa28ca9166c78effb8bea5d14ff7d8d838a430ab108b40b97e03ef1990a1bf4b04e06eb42b1f6f2b0cc60d6641480fe931bd3f2e04762a4b2b1dc86ff6ac788025b4616dc32063e366ba}
\pessHexLine{4db9d589f6abcefb87ff5aef9f7e3afb2c847868cbb5eae84a35088e57b79be0742095fa553c120b626d5375a8d5ac1a4bc781dd6bdc9a00fd8ea5ff5a43c8c8cbd0a824908066cb21e49998a84bd16f66232dda8125f1fee8a68e7a9fdaa2557b13a3fa1be19ec92e579b1fceb319b87be1131330ef15bf14f61437cb3d6c15366d67a31c897b3c76164d6854691bdb4d0124a1ee70eb06f5b939ebaa812837}
\pessHexLine{834da61d07955448cebd58a38ccae202a00a13a23885167ff6368c1ea9515e680a1f8b7e2fd42b0d59b4280ad30991a170a2f7a6af8530e9342ad58791ae506d588e7e57b12265d3500cc7ac2b711c792fda77eb1ddde067e6a7ff64c5d0e2469c1e39ca8a02df14451fd1d52936a257b856de4cdb2d5409720e0a2fbc786b7cfd39d6659da9428a62ebb38b3cf2e9b6de1821054892c387b5e2feaa858a126a}
\pessHexLine{65c487b6a22a18c541e32d80f975eaf9dbf6eee359cc91d428c481fd2405c57a7acd6c5fc3abfe38e657b48191cccde240018b15ed044178aefa9000bc11efdddf3eacf9bb779fbebae85e78c5158abe6d48e9a1f8ef49ee8c2128c2acf449f6aee2260c6a1745366f9a9951ed1caa0e21d87b51ffc77a9522348e73f4732dfe064179894491545f4b568ece8b16c13967b008755643db9b6a40513ec3b5f9e6}
\pessHexLine{e23c425e3cdb549e17a82ac700309649dba63ab800d22e6476107de49a50d0dd5e29b3a29923c422fc6e5c5d0f035d3f18286e71109239f32c421b620a0d75d1893878c540921930da25f4a025abc8252ce0177bdcdf38bbfb5e0ce4f25698e10a3191b14db5f89a0abc7654fd95bd70175529a8e2cc02246e319519e9ee32cbd356a6aaee6f87391b539c3d0dec4044b31fb7fc0579536661112fcc6b087e08}
\pessHexLine{9147e469f1aa10d8dc16c10501e8e33ae806e91149e666ffd33f9f0720ae7dfe30254cb824a870c76d0e8720b12df11f91050167bd54ec4513c34edb314bea87f0ad5672b4f9d6c9ebaf31ffe5ddcf3fb54f27b9a4a8ff0cfb6f1895191c9c639e1c0d9ef53666ad4ea6f75002a6115bb0a91865eabae86cd737ee0fe25d2bfc447136b87ef589f4ee9566b641bf59c54ec46b6139d8d7562dc033b7a0e0cddd}
\pessHexLine{b8777aa34adfeb41b8175ead582d097e742d6f012beae81c08938da4d2b2b7763d8a31fa0dea32a8c872c727e62a3cd40e1bcc07f1be5deb42651243c4825384aa980b1563c8c2099cb195a3b826a86069763c7cefe65622c399006d69afc2704b56f36bb82b0d2393a376130288221dfa264220fe88c0212a2d5ef4b5c439b467a21e8c035d2bf8b9b96c4e653f5aa0bf2ad79fb0f330584b8dc2ce62c5a512}
\pessHexLine{8248ea765aaf93bfe762135acac6206499718bd5d63c1a24f40d6e50ac6396fbc82b17635d685789e144bd2d4171348c2213c9c16772ff61b1395be1f896f9d11db96c15188accbb0a85adb7047bd937a735116649588755bc67f1eda24b439f13e368ca7c667a5665a84fa1653abd163ed69b93fb5bd0f96bd46bf36f618f211c89e5785296095ee86aa5320b8db97695d50f1b7b07cc1ee5d071d79ed467d6}
\pessHexLine{dab9b9237e0df7f9a0ec34d7d598d564b21fc503c155a3955f4b3e5abc67aa8c97892d58ad553c540712ce168d5034b96f492a5c87e340e797d3d443c08ebd233e21ba98706fd8b9a1a6d4e8206a35a26889aa6ff149ff372c622846db037d3ab197b7457d55c553a51cf17dcbcdaea0c4561a6d1c9c272c53b03ea7d61aac53f53b7ac349a8beab76e8b2edd1cbbd929e131388d175b762e38ed7d27b828a8b}
\pessHexLine{18a65d5d3c280b4c382d607114b2b750aa76bfc8e24a28b5de4836ffd7878f9c01beaaba8514b5c59fac0b8d31286e0759bac363c550b8c21727419054ab6a2b07090830629a10419fa53c8af887771fdefdfcc359ad180ff81e38bd1255082aaa64152bd6ea9336bd55e9d08feeaa8fd8872a976b0f63a3d1154cd0b83d0a78bd3b5cdb5a092a16db57bddaa9079dfee8840fd8810c9542a51dcf710e649721}
\pessHexLine{e5e6e7b2bd0addf85b67f2977e9357bc4f70b603500603e49c663a3de866bc03b9850e51d7cad4ef34445d665cf4996e1b9b5e2bf9aabc25e4cba3a47c28d94d6e3637ee2d996b56fd81fb5565739e5f9b3151a2040bb88159faa7c8ca4571b5b7c4bcce04e2ca95b9e7deb5b51111542e3fce3bac49ec12cbc599527c88d8a86a4537617d6e238c96b9996f7aceefbfffed2907a84680f8d22aaab839701f36}
\pessHexLine{27f7829d71529b801f855b5f3dd58c4d58bca25d08c599af208d2fed58efff76f8403e7d4083eb37cf02017f56b979ffa2154d2ba88a66242f9282a06d72adbb636529bda1d946bf1d0a6a310b0b99c2b4c00a91e55eb8cf7be3af70c45d53bfca2766bff43bb59fcfa76b4220bbadaa254ad7699fa90997a387ed821f0e7b9e94f48e958785d2c58be6103c11f96bfa34eb9509f0b7fe1677de0cc4dfd21898}
\pessHexLine{6640b51e693b1175b1cae255f1f5a1689aa313c7a8c44523ec1e52cb1eebbd68e3fff19bf9dcdbfa9ebff7f4f1e3d3dfcfb9a6732ce55181dbc688bf9b0e826b394c6d4ca735da8a92dc122bd0ceb040102d97b0a253a6332dfd37fc4e9f35354ee74fd88d14011251643154daa38422f76ad6257018c656557c4e6bb72f6523cc33b495540482f841fe6ff8958e29a6d3307a182a56cdf884f69f174cf06488}
\pessHexLine{ccb04103285051d9cad5e9379b879efe685935caecfaca4dc91b7fa17f79f7f1d33f7f73dd996c457a762c7170beafb7e1857bf5911a2e0585995491062deb36332ee5ad978689025941c079c5ff9fbfcd4b83dd18954c7d443acd20eb2094bca64abeb86e54da345cc30751576d74fd7a531800534051043aacc72be74e6ffc7db0c6f8f67d1b97cd4a42e76221c5e1c9e15de8ca31dad1023e5a3398d3d344}
\pessHexLine{8d7b7c2c5b1c2fc02168845b58836aefbbff96dfe637c7df3bddf28b54da6018637019333d1c8a946f8ef150436f46638ed24e9a5ebac1a59b31c38e2fa4ebffc7fb9e3f7effd33a2545a562ad8863aaef30d97447137b7518e0a9ae631a754c1fee9eb4cc9014c34335fd7fb59d5b8f5dd775a5dff32b04bf37b8ee9747b51377a713c58a69770768348475b52a28914291746c34f2df7b7cbb44f1549d9258}
\pessHexLine{750e5b866f22c53d6befb5e61c63ad39c7b0b89487270c1f9e19c8bf7ee837efe9ed7fe4d6884053148cd02616057528100c5b31924aa919a39a2964d93747380b73b72e3610b1de1603314f74063d339c3f2c26f81eb67c14e4819826a74d67021743c31657ff12ed1f461bda4d5afec425ad51ba591db57133ab6741c5cb633983d3621f7aff18088f6631c276cb5808b411fc8a91d1b6e4c651e287ca574a}
\pessHexLine{48bfa27fc14d75bdf823bdfe8f7622a75b3869dcf9d0529f5c1b75f4c204dea741fd71233d8ee25fae26ad434f130592e18a7534095e1ac4ffbab95be79bda5a6d21bb27667599bbb22a343f68795c4b6f6797499b701442344ce996a5c26efd618510d8541747239cf5ea9004d46fffb7934ecc989b96ec48facb1dd2d616386cb031d076661a468ca74e6e220bf5c9442c21440afc326695766d403fd7a9d3}
\pessHexLine{6f16ee2751f0fa3463370158d7b0c053a673fa942aa71c3e19d39a710909c5a575cc1183509aad9797f2c7419dbe28610666c583de0aa38d15777295454e4f6cde03b3958d392b4d8e2a1c9e9210d60eb9a99e3fd5e3f8a2980ee99c87cd9efaf985ebb5b55b47a2e230bee0fe338ad36c7a82e99511240c486709c8da9ce9a38965aedaf562af0ae8e782feef1fde3c1c569ecdf628d49026d2ce16e17ff4e6}
\pessHexLine{92c747ca88d8aab88abca0555c6616c3f7ca8f6309bf2a090cdbbf6c58af7edbde8c757bfb484cb88bcfaed496f67f30fbf0479b60c790c5682a1ad0394ee700f842f2da7c4dfbd2563138ae12c6178ef1ec36162d7f3214fad71c0eae86f46864526c2223e641b0da88c831940d329ad3eb7d93cfa3f15f203c26d1ffb81e9ca52323b0b40dcd76bef4d8fba176a33293ba5706630e1c596491dddc98e95c0c}
\pessHexLine{3562a3c1f5ea75afecf76fd62f2f384eeca772f7e4963c1fc29f9601560601f5f2bad851163a69a21d4c09b26126f650c3178b8beb9789ec9fdbdfde7e3841fea524c4869cf3c24134ec2083c8144a5e166f4e7a25bcf02f3d6cdc3366e1cdcd254fc2b6eb0b05f5cd87dbf7378f5137edb2aea57618b78bd1f724eca40c5a6dc2ba433052f056a88e1b5fd580c404b9ea94d61d9aad297e99d09eb09bc8499b}
\pessHexLine{4d6551897c4de5d98d509ea1381f73fe1cff2fde21775f61e883eba58ab1d84977d7133d0f17c5f5fa43bfff9427434456c962f932505316d46d2e62b3ddb5a46cc10362e33b25b46718c50ba8ec24aceb4574a70ff9baa57f5a82462ddca42467d246271cb3b1bd558b8db61fc3790e1f51142fca34ccbf17c164546f994d6fde5d15c85946e8031fda4d66479312b7df9a05a044411acdc47a2782be2eaf15}
\pessHexLine{f43b300116ee0a084b44bf55a55f18cde3ced42e38cdcdb58092a50b6008caa584348df86b15e7677c86755d30aa15f2575cce7226116a7aca58eae9c7f306be5100b7afceb5aa67ee413fa4375d0f03b1ea69b957e56d1aaebbc321b2abee3ae3a7d60dce4c6387c174ab10f8b3a1e51321bcfa7afefbdb9b135c69307ef23635d6068d342df38c9df132d722a9a8782551c6d279bebe8960946718d81cdda5}
\pessHexLine{d787f2c48ef666d9e8cbb25a1d614fed5971585399ff88da38089aa14591b66ad6e6a65b65cf1dc737313101794550dfaebb1f3ebc7f58f5c5b5d09e72b97be7d119468fa5ebabb99c5d151f1b2160e18968546a9ea693ac329119971338302f0ee7f16d2692e67d0d25da1e042852ad95ab9a711c1e28f7afc8eca08f1cef6afb2af5158458b56d047b95f35e10c0bb574fea7f1ba58d1e3dce52faf2287d3a}
\pessHexLine{133293553d3399945445f5633bfaa5d0612ddb28b94546cd84d1667d69043f01e9e3eaece988926f25580f4a4e24553a35d6ae061524a4e594f20417a7367643d6133578badf5065c0caac5d19d1c7568f932b4b26ee270e43c3d918f70e250b68655ab00f91c663324fcb0507e3b6e6e1d0aa222e5c1453cff3aa800ea993f727295fb0d808e4a9bca155213078f40969930856688f709d514cc621765ad4ab}
\pessHexLine{2c0eaab87dce81a3ce751fecccb5bac68c2d6b42fe84ce0fe38201458581714cddda3c83739e55fd08c28413c71c15709423f64eeeba68cec8b40859cf5920abe94b6cdf71da69029ed378d869db3533d5ec1c82189e458d438958a5f262125dbb2a9ce324e80febcf37efde9f6cf17d685128b972f3add7e594d25ab76ee9bd2c7d9c43072f18fa6b55a3463e84ea126e56e29569adab423af77e12c3a10323}
\pessHexLine{1c33c1ca635a1f21390a92df2ad8d5a36f2858bcc533227e1ce8e5d33369696c78e2faf6d7c2395bbc7eeb614b4fd4ab98f4adbb662222477175c149e516acc83128dd63cebae668418bddd8c6495d7ad9de3e5ec15908c5051a06eb2e39783a0f526a2df0dcc6c5a4b73161e416e8dbb248f46571c182520c6dd3f5654be4f50d8dcac7c2106c79ff50f246f9134df93de99ac552a6a395a6baa81f76e55443}
\pessHexLine{a4182ce564830cd56c86e3cd64b9d17ae9d6797098228488636821cdba155d477a1ef38eb9b8c75b2853340c178418960f3b0a4cd932b5548c1323df2f7ef29369550c7a3a557ab44b835602d9bd6620bf1be8f80681b6547157ac4c4cf5423316caf5d84d86555f1ec571737522c0592d6dee412cbe31506144f97d400e37f4def1cb1367f32a4311f9a8cda1c950de62905df9c4befcf9676b71277d87de56}
\pessHexLine{9f021e0e840a7a1dcb08a877da70949566ccfa28ceec321752dc061bcfa61086092f0fe12c812fdc37f49ae916d142c79187f3be7074b60a9545e19f1a1039de1d3bdf1ae7c420aa550ce9f6056be117d2646336700a0109024e250524fc10d6da62cb0b6fb6d61112ada1470494a73f4ce2f44ebc0f333ef755fcd37ae0b2246ed084a5acea127dafbda7b636a54cff8e343787626333439104ba65c542c122}
\pessHexLine{41b4a1d6e79eaafcc20d012380691a3134978a9f76d180845396451e6170f7855892e0ce1e09a77725848802df446d25f48b9e7e4613acf1aa08b61aeef7123398bbe0d657b0d151ba2b28ea36da2d556ba37702c545a9390cbd8bfcd480f8b3a2e03efb84e7239400b15fdd15dcc80de7a3f85633d2dd95adf539846070ba328e612e25e4c095803edeb2e3b218ce7623fd8442fac2bd56f8bbb0e2b1c56987}
\pessHexLine{d4c28c741d61e4cca0516cd6212c07fc623e119d92785918e720664c618252487e54e6a1a51f9074a437bacc680427f4e66b44fbc63ba426c535453869fe086997cbe238870a3b0e2f4614b9167783f3e3a53c900f03a2281292cdee837b73917a619946af994b22f42af1eb29878b67c5f1a00d796dd11f215afde0094fc3858607c6a75a16552b84716121877ad8676e3db6738a35943db708ddf80c41bb3b}
\pessHexLine{16a2f6c4186f3fbcc1cce7d53ffce5c1d04d4b087d2ceb0c2665cad45b306514fd7715196b0a2843c7f4759841dde072745eb677954ba4173ffe9f6e4eac615a8cf4bba1315fcb70a240426033259f31504fe819665b5bc484aba05ed73b0afd8ba89451f28b9ffe91af7ffbf6e470103301016aac848405b24f0cfcae11db98bc63b17925adecc401b036198c1a3bec70317bd89f4d534f44f1fafb53177404}
\pessHexLine{33aa453d7ae8bdbb8aa45c143c00b02a17658ff1f41a4eb9315405a892bd4640a61062b6edf31effb36bdcab83a79f4c740face411ee8b09355ef4159afe1280127a5d826342f6a5738b62b1e5ebcd6bfb7abd0b21abf6e2a7fffeae8dd3f65c11946e9be0b8aa83f0a7de37735291f9bd9eb11117b59a47733a77c889be5d87cbc536985d84cb1e7fb4e9b7072e4c73a828e073a8e50628d78e134f10142918}
\pessHexLine{51773d1b43655c2768afb175285d2331ecbb0a8b52fb4b03f99fedf6c389e305f7b3616cec84455b0c56dc9cbeba8cd6a699bd18848ba72893a9aa5abc05e60d059eb6505e79e6d3efb9d3795d501914528e5660839356d5e6e8bd40ca60ca48df3b03935ded2ee12adb9210f4c28a4f2fa0facfb6c87c7cfcdfaf1fdf7f7f9f7f7ecb56f8c469bbe83d2272aa34ad681d5684f394192277e84ab9381a168580}
\pessHexLine{6fa27e97d5e650e1a840caadacf0a2c7fff5c79329f8c428fd365678bcd12625b4bc6c52260a08710bb536da82cafdccad60649ffacb0b42713a11ddf31e0c327cd4dfb65baf4af0d9ea27f38c8cd6c405792a465840808f2671b679ceb36a5b2ce34211668bca4ebebb9e5ff0e087db5dc836e88faa819b7f5a3294e836edef291b6df1accc5793726b7210d8a54f607dc5721431f6f83962f4e0c11f57d9bf}
\pessHexLine{9c1a75e8d1e89f16a1ef6db000ddb85731f229fc85cd762acea9e0b8b6380fdd11f3662e939d0aa0efe105cf3f871df42ea97822f0884daa928b205752d6599c8e628787292fe52574a438ddf4918bac91f0861ff192877319fbf6cd0342a2b75d904313a4b03e79c18e6947c546598546ccd87341eb4644ea46d8043f962c8cd0c342443c97cbc2f885a3d198118545d28756d26ec479f2d1f3ae6042d6c63c}
\pessHexLine{144338e6a2f19c6b6b47a1325defaa5d14c9dfdfb43fa368f0290a31b3aa75b99df0564e952e6937bc163be5d8697b6a611a64942a43887d0a380212d3fd8c98bb288aa70ecb975b021eaa2d0d776295b721286e16ded7aa7c782ea820382651626e186033dc303d3eb6dcddbd6457fee9cdcdfbd3392ab3024a59105f651b2b50be100b1dca508e66261bf0375b4195378b1f551b5a43758063ec119a7ff9a3}
\pessHexLine{cf7852a3cb98d3a8d1b8c743457b84c984be7e6188974edc253021e04c7a88a339e6c1b9f7e2eaab5d10c2931fc128ffa2968151a5c88736093dac0ea307a140114a2d1787ece5c6f3b2bb816f82d68cf66e5156bd208cc763a41e77bd8c57e66630a261b18ce896529798ac68bc02f4b4d47a21a7432d42cb418ca666cfc4cb33ebd1fd95ebabc73de7aae69643dc1e2323fc0887dba50a81123e9b63f988e8}
\pessHexLine{67c71fb10c3db08cac95d839da227b5ff2f057fff0435ff341b733bd7ad4875ec5c657ce517c8d866c6434e90f4902ad68d6efec21c960e1bc27c77b25a76dfc75619c2dce5885139b9b8707610b02a45dd960a59451ce76a285192d49c345271395a29087e149d52ecafe73dd519f0de7b74f483071231211d91dd56612a45082c09a88b49d5904d18a43b6586c4986bfbf582c48e13725117e842b433a4ba3}
\pessHexLine{d58826c6301871aca3e7a4afb38e07cee60b0dced11e924146f9dbb58dc54e998ca08a63c61eaf8ce7fc243c8ea44ccd848fdbf45f7a4ec0bb56ae52ddd47e198a55c802e6e9b3b067dce85609ef85a63ff3b278feb06e39023d5dc9e86159f4bbc5abb47094bd85b4dac2b582bb016d29d3442cb3471c9681473110116b948457aa9f6b65f885385eafc78616880487828ef60c58e8782ca40424c344305915}
\pessHexLine{16e7d53c56c05c463cd354ac2d5aa84288bec597aee07ed23690735545cf5c4d99e905a91313cd0d2f821c0e95ed3d2777d3730ade33fb5184c0e940c11f39be2c9f3d41ad1af5cab90d6f76796abfec6cd07eed9c60546d190c5ffa08f753cb0d050261a0852d8375cf2c2cdfb4bb3fdf9cee87c2994613c2c2a2cdeac9707afa368cc554d4730cbe55deac6f35e2e46d9b961ee29751f9eeb9f5ec11bc0efa}
\pessHexLine{82388815fc67d067d4f6d013544a545eb9680968c46ced88ace48a2b9c1244179e10efcefd9959f32712fbf0d12574e3b4999425f547fa688de74809dfd9be8fa11e8c1b950f461b33a8c2b85426aa78abb4cf77873f7af439b636c9ac891cdbc29c187ee18256b0cf456451246be2c7d1da6692da3a2fa0d794c44de31574e1cfe73dfeec503d29bb17d5ea43a702ed4d6fd08bd60f2c30a345d4bd365a1c4b}
\pessHexLine{9fc4b45d520fe257b65424fd69607dde630fd1b647142ed2742332ac5d2b586e632bed501714b112628c36f41892b0c31adadc8ca333d0bcb49c8f5367135ef2e44fb6352767eb067e20c0cadc554fb8212483d5a80b71173acd2d57c383c14dee5eed61a515694e51256f2f79fcb7a7bbd926bd55bd68ab6cd9315bc1d1d017342cbb7ee0edd3644a428b0a69321410f137cf83ee0f219a6726933fae37ef4e}
\pessHexLine{6b89fe5c25c1aea25ac51cb9c2a8f8aa652de1c4dd42145b165116f4d082c0c7ae4e146f5411e9a72e2f79e8a3ef8ca5994a67ccb1e286e2182bf03b59d7399d308d294bbe79897a4ed762572a11cb6d0ca9287da5173dfab7ebeefdcdbe39fdce9c8742cbf467d75883c0a1be6f64d859ec3469a17b2e8ee3cc3b7712a708ae1579d7474750e2653ff937ebbdc0c289016476e85f78db5258bd33eb2c76881a}
\pessHexLine{1f82bea225cd0ea4a1974bda6cbb57be4c6d2aaa0b91d2e7aeb29f70f8e36eb78442bc00383ecfcad6ab6178976c45d61b8339edbb46092b6137ec76ba388b411db70f44c0d6250f3f039e62e3c24785361355cfe8db8e7ab4f2e8728686c71a444bc41999c61623526ed30641bf4da97fec55af09e2fec8ead3fbd842317afb853b247145a17eac058316e83aac8e378c79203e51b08d57698f0de748bfdba8}
\pessHexLine{a35f15ca13e639051fd2ae751f6c69debb8d2d41c3e8b5fa7bf315ce4e686e30a6b664b97d9eb1e68e44e2baecf3dc0f689edeed9a8e339eaf622a25d7c3ac92b1fd280a80b8bc6114066fcfbd6256bdf78c76d398e0add9f18a185e7d7333e7c9497672a38995d05f96119c5c5c154d31785587cc249f7221f205a3166e5b9a9d68d5411cc5a1c67353d4af852208f4feeec49ebeec8430238632385fd372bd}
\pessHexLine{8c409e2b389b62636cb977552651d5f2061926665d5090aee2d6f59a88bebd5bfb2414583c5d10deef60c41fef05de3d937ef4ac1b310285b3b5bdb22b45c9065f02ed313cfb6628f9fa501ebf9cacbdb45433c671335bd05edef80388dca369db86b267120656118974e379839199f6b73eb11842bf26a2d71ff6e9cbd9dba85659046a9454b44d5c1dbb6fbf468b620cbb6cb65251ea2bfe90d7ac410452e5}
\pessHexLine{b0ec290465ae0fe5f1cb21e51971852410e3dacc02c87d69810bac7914a75214ac7061ec30c52439f3582a405c9d8a4ed5ebb6d561cefd096da8cad58cd6a241114cf04d1bbc368fa63ceab7e5e81b511e6a3821a1b662430aee7e2e28e57051244f9e95ea4fd7521191edc6d23364388f151eb1e6b06214e94f05e72eeb44767c441545fc260ca107ad9971d96efa67e1cb13930d0e3f917c5df43114f4d970}
\pessHexLine{7bcfb60988b5a0f7c1faa4c957fb08438f007d537a161cdade5e14c1593b4de42eb617c13ac8f41022c01bce84bdb469709fc5e0be4d44d0f2121df24cf5557aef6c1da35df61ecef90682cb87755545a2153fb0c456f6490c483924bb2a6c96b14cac2df8297aaf62242c0e2ac236e3ba30ce4f5fb830b498e1098ffa4e6f1fe8bf4624d13c438d28d6faae5c47938956b05e8ad66ce0feaeafd0af8ce771eb}
\pessHexLine{1d53ff4ae9e23d5b445bab26897cdf0b5e66a362c071613a68b61776dfd8b176c4886a136819f9dad7f34d1b776f4f1a010b56ac02c75ab636a259c064b99b08db46a308661b45a885aeab8501783d2e58a790559b9f9d3dfb85689e9a13ee3b25138fbd8295672c4203e8888941ce099e41482f72c25832228b6e2ac915141ed07030edda405e3d1252294a13eb98a7281b2921d199a8c8f654eeed7858a443}
\pessHexLine{f77a3b33b1f0b0aba24a3063e69585e1ae8ee789117cee5ab6cbadb73a8ba0ac0af0088557228089b6722e481129e1b52e9211950dd3f4ca76c27ffabd1786b46fde3c3a50a0f00842c11bbb324c1e5bfc4acb5a6cd219117eae671c1a360c957777a83a727ea375530471ae8ce329c03bb551b2a0a6a8ae577db401eb69f1c1148e1b90125c1514e65ae2a8e6395431226cb6264d6f976df17b49c853bb61bd}
\pessHexLine{66d418b5475401103e4974d4358b77fbc41a4d71da3283ded84a4148b4af8db754c4dfba3c137633c9fdf59c77a7c652330bfa88094db86fee0b9b58550395652558659a16e6d26602ea9aa9bf2b3ee85213f013cacbddfcea94c03fbe3915e05f6b71f7b0982a46da87f60b141e9037a81e0f77b393b188bc37717c014abc2a3ae71d1c44fcda837e6ec37af7ea9bafff247a338f53fd57ffed66be597f1308}
\pessHexLine{f9ddedcd8f270e1d146fd4156268488d2997ae62840945792202764d09bf68a57abf6acd7959fae0191af59c4b5d11c9e1fd7277f3ee746e04457e83cc2cb96277ce02043a6ccf29c63d423bdcbc91a2c1d1a745a10153fdde9db32131f62f12cdab4fd24527cc5438be1ef2b4d19b91f1f45c0141c911853f689ac2bca118cec1b098b24a73b619efa296afb35f26b087b21d0a201dda9d0b2bbbeeb79080c5}
\pessHexLine{0218f5269c0e841bba1697d66cd64e9a5b5b0983e940d6d34ef932319d6791d950a3540d46fb3999d95399a8677256255c95074662081767d5c8adffddf0371367b5d63bb3dc9571dd3eccb2bea05ce2d0cb1d2a731161716598bdf3a6ff88e3a6224216cdc68706a18481198796a032cc6cd72cf047d3c3f4fbcd34aa12d59a052127e557510d8bf2365dd3e0cdaa5c6b694218a89a8bbed1d01d3d771b5744}
\pessHexLine{f2cddbf9e1b6ddfd7eef77ebd458cad96e8417add7aec774c0a34707aa4bdca3f1858a18901271ec6daa40330b2eb4d9f0c2f4d7bc9a6f6ffef2f6fd8344648da117950efaea2c838d660e315415a23e4651ac01b911a64d8ee63833940f05ff9a40b87b4a69fbf9c13c25ffb827ed2a4def618b9c29fb8f6a68e0525dd2738be7a6d8e7c1ed0a291a71b6a8d4e01263cce68a601e4a3b6dab2044bc4c128034}
\pessHexLine{4b5f27d3c68bc02c291109dfc1d4495d8dc3d2a6351b7176547e46752a5c1bc8e372110b03b93d1d06d623aa406d5f1a2667b8aa8cd294795266c44065abb7bdc54fb696320a0279d579753c8f5260f0a155a6b2b265209506dfc8711477230ee7e0b87a297a134909a730af2a1cb16cd68a6e7d5efd9d5e3dda515d89efe827d3f758c6e0f130b2b2ed00ef22bbb2b83fd96de308acd4d3847f536b2e746495}
\pessHexLine{e64565e2bfffe1f5cfb269fff8663c32c713655d3e05ce36449999bf08c86fe6e66dc1d8cc47329f8b8a75376118e13b7d2ea5e23c1b67691747747733ffbcce0414a2968f17bea8565003afd3816d1304ba0b6b02282d5661c23b2227ab46a1f1862060551eeabfde18f68c68cea4b805ea9db7a9b8ae2f85a380a8be119a6b41fcf1e84b0f821da27142182b4f47f3be6854df4a062dc52bc339cf3bc75597}
\pessHexLine{30aef26ebf976e982326a3dab8e214c465ca27ebc1fa8a7a733863cca2eaea84d2959547b834a0dfb6bb9333673d220e9cd959c00cd7088af6389b179b5418c1d40a00d772a96bf8501bae998e961ec1f6cfdc897c368a9f5ece898044dfe2cd435b5a09f67045ef9e86c9bc0b83881bff07bceca772900882d06bd0775376d202bb10e57c0ae689f154ac8327e63c4938d5e5d01c9f82ca80d9b5f274347a2b}
\pessHexLine{c60a2a3a9106b4a118d1c3fc0a61e4ebe2395f325a9083192f3b9997586b2b0626dc4ccdaa05cbdb3e2c36a7c8dde993aa8294c3f64150c315318cebe279fd7efd78e20f15b848e258ac8d7eccf5783d47a5a97146a80a3939ff669c3892a2d3d69b62f2463b5e1ff2ca5030807e946e46b50a26a0bcabafe39db0decca8ec3444dc4350eef3aa63c286b98af6b694b9f0b3637501239bf3c5019dc3d01e0e1b}
\pessHexLine{d4559abece447e373b013cad9fe8b5c7aa480380796624ff4c11f6623ec6ef6356afd474792867da9a4f140944461282615e2fab724fe063856657ab002aaddc7a97d504e1b345af6840a8ba20072b4462fe7f04f794f29c9b4e44a66a9d0544b904798670fc4c988fa5445f71a64f721425f32e8c9db292523738e9e96b8e2f10e6135f768c9dec2c884707ec67941bb5c83a078d4e3928590770364d65a6ed}
\pessHexLine{213a3890a4b8379c9a3ecd4ba33a946d1ecb0069016b4b45daeafbc6f0c7c49a94b6957c8c765e32d6887a74a529fc5742aca2b2c50be0f62628b72f2eb03f7fb6f38499bd725f1464f7163ff96e5badd45787bb403019f9a6442b4b459d8e69318ffd2b5d46476bc7a521fd8fb7376fcea3894863efb4c44d13174c3d311598d0e467122822c897163b122c57cb347e341cd1902d9aebe2daf6518ae853a95f}
\pessHexLine{7a3cad1b55eb274d3a14a3163786da4ae443318c2ee6b511fb710379508f09f65432ad3b0d7b6d20c729d8a7f4346de887979fcd1e717da5e8350e9f97d0916bf64a01021b61278f07e68e87b0f75e1b9fd150ae8ee611ae37c5a7626764700cb3f734b58b2bcba5605e52eaec83431fc4815440c4a5b74d61a4e4f1269a5787f344f25930e5a45a9b8f6e52d4c119d9125cc4b612770c83d8b8d59eab4eeb97}
\pessHexLine{eac6b4f9ee01e9bc4b43fac31a1feeee38203d1ccc4e98d84afac3c35a4d2b55b9669788e4a78f0ed31ce3bd43f85e38a565ed3497b5eb2a7d818ea1f95f97c9f86c3cef8e31e4f36332210b51e52c82b5b15f98a987c262e5167c89785065b7c1074a1b5ef525a1c4324b451572f915af0feae13a42ce2ba18bef4df6e2c50d351157d0fb053e3a9152d1414c5ead88629b4104961350f295a93e5c1fcf7906}
\pessHexLine{a23551e5b3ae826f84be44ac211b528178904b48a9566793b65715aec530cdd1951f940266148abb3ea607a0cd1ec6dad91bb2221a2b83f9a4c5155e284514a0c7e0a3ed2ee86b59c634458a9a30ff4acba67af1ce7ffde3edc981f8f25bd8826ba128daa1afd34c5e5d1cdde411e9efcc7a23db2441c8e2685218fa8662868a33ab625cbc9a1f2ad57f6a65de9c3b25c611034763d5f1c36e95eda27c53d660}
\pessHexLine{82a529410dc7d122dd1449f48829b7543f23eaf04be1fcf18ffff4888769b78af88548f3b847e4c4aedd550d047f8499bbe9475728c71f0c18b5d8cd36b125134a52edba6ca51c51088badf1fecde9d588125cd302e842d4b394c2e0ae4034b217dabf96eeeb8e0db37045e1b4ded2b7c796aabd6151d42e8de5e17ec68fde0052e7b44394c2b636abe92a8f25ee7ed881f5cc999309d5344e36618178187301}
\pessHexLine{19c6a5513ce21579204dc814cbf65bb0a1739c9ea21884a73f301dd3e4dc4f33dc8dd4b950a0b63c073f56f1ee8bc3783bdaedd78f26dc1a139d47fb5b6ecb8319e2121a3ec4d644685c4ea1d315667ca2e9c84c5b559fc4d01686b0e5d2587eff9775b76f4f1c899d53c658392f2c1d31759a5cf8b695550bb79f429a3dfa7edf29eb943830af12d568c18650fab83a106e7de7e9576a9cb3abd6297529b736}
\pessHexLine{e469b551052c0c839f2a8d66047c5a8c9299a37d7d55067f03f39ae12983dd6706f4388ed297712dd0cf2a828c922e0dae22a416259e91b55018355bd6f16244a7bc58b44a00f799e235fef2381e639880f80bbe7da8758cb97186e1442e33060e7ad1323556544f8b5650782d47fd4114400521b78bd7edeb0ffd3d26c80fd6ad96228681350a0c886e86e970165392d36b987d61310bb85a13d98a94d37213}
\pessHexLine{c5afad1513b33197c6f2a737e3912f91d8b551184eb58d7663cc3e8af30107a486b18b708948713d6612d79c829fde18bfb5af51146917a7b67fa31dfafb76f3e99d880d30241970dd60840947092c0b0e8912959cbca6922b8ebf457998e4aad5cadcba086fdb979d577c8ce4f5fbf6e793a5923b424222fcd663775313745a104d89746114adbd72f42f0a7393e4aaf08ade4a3b5a3d84c65f12caa1672b34}
\pessHexLine{30ee1b36be1ee3c30f1f6e69cbff78abf771c0f888f144aad499d41ca7c302c3e338a01d476e494a45fa1b7a2dd1e728eeaf2f589c15a4e32c4c6b9fb25abf6c88770f4421559154949d709243cd74b85111c5e9717a01cca6cd35626d0d5f2aec76b2d084aa9a36c4c0fedba72f1adbfd19c1b71fde7d3fdffec7a7d5d66027792d088b2fd6ef29aeb7cb44e5afb5310484b5e0199857faee75bbbd4aa45bb1}
\pessHexLine{267df01721bfcfc6f871ece564015a1187c131f7b67a6a8f2e8977cdc9c0e140d8cc86edb3a9290ad08bc51be5ca0cae1fb631e2f625a33bee7a1e2e3e534333e2380a02fd571a3856110db4056e381beb92d95d6bc1aa689020f92da21196f72b7fd1fdf1fa48f38f304aa84a6299515a2ee8a83d6928429142a4f3c4cb16c4d09825f82f56cd2c7a9d83d628bc1e8dffa2013e7875a9ba833b0c330d96a6a8}
\pessHexLine{18438362abcaf498f28eacfd9cbc787d5588cbab08c688d998d5f76f5f3cb227481ae27cf442852e3c39b1f6cb91aae89776876f25c73eaacf5a96366455a31d9559f4fbb6608d90e1977f7b2748dce7a5ef252881be2d92f7fa6462289471d1b85c8432f57f51e7cfa31cd299b40c89666a679bf8dc6dfbafbffbe3ab33eb6db3eaaa763282950e7fb06cd21c88898b3027a559cc88bb2b019f142c75dcdc63}
\pessHexLine{35c5a07f4264ea82673f0163b215a377de46233e9485a57a1b53e507bee4046dab500edd0243f8720c4eb2f5858e79e55ef5c6ec0ba2f8a6bdff7efdd01e686a6961065b85aa7d6554c860581853d01a1550d24a46f257b955295e7513a1f8bcda468a0c6c1c92b9ecf10877ff6109eb9e9cda0541497df1cea8adf3dc21ab88e06fda046484694c12c6d7dba20194c37be52bbfe361743db909bf30924394f3}
\pessHexLine{77c2736f4ff2b5ca08461e0be970e1db70742c449c821490594689310f8ffedec0e8d86f21ad8c1dcad4aacdcfa666c4f2d8a35d40b2093d46e368ccf273a661c58099429cc2afa2cab16951325225e43be9059a4e956e5406445ffee48f12d08f660abce745a71873ab873a3ba287d84facd5f1b2d61ee94204988661ef3c11378f7504fd02924ce6e571fce39b87eb418fd2135cadc8a147d548178efb7d06}
\pessHexLine{f73c16a51d55da8c9b9c4f43a1449b383ec42bb9a567f73a9d47f00b6f24b98ef36b12628886abb5926670743a345c71b54ff03f671c595c9da664e45355144cb13659db2f8fe75120ae36512d2a33561a0501dd6df50c845ab748dfce0ec950c5c308425539174d6d99ae72dce4dae5813c71c78f8d344acf1cfced899a3c7a6379f31986f66b395ac25accb58ce604fc97b75891cf803b887d792c8f5e0606}
\pessHexLine{da06d13f6f87a11f0f956981e78a85f5d24f3d4af4c20848721aadd2e483a3136d06e600dd05ebf4fc25a0f1278ca40c8d56b156aa7187e5ecc6efaba0c881922333490165c2e2428939abcce94b09a9d617c470aedae993a14a88913b33c571ad48f9d43b50c9c7c880bebbd039d90ba5784c9df04e4d48ac6a5ff9bd5ef0f07b6876627066111bd42698aa059d5916bc7c931e5bf4642d46cfc4b378b1f0ee}
\pessHexLine{10c8a8bd34745b23d3a8aebdf8c93fcd1c3d1e9e1855f9d8ecd5a732804849d88263e27bde073191368d63ca702252abc70ae588fc8b8a3275af8df1ec3bcb93389e4e1082795c19d48a2db4707c3b14e2e6501d8bdc91eb03910966c5484b095c255655543c651a2ddf67c3ac9338fe7935c43c1ebf106525edb1e4bb995bb85ec927552c27144f0c2a23a6f4d639dd5250860950c6e45446f42f05ffa2ccf9}
\pessHexLine{53208f53259a1d06ed58138cb1e8390b777681f3853bb9f0cb1a58854da66ab6608fd6cdc06acd4641797fc1caf897b748f93e9e8b8b00492104fdac551842457c4fb387e73696c908bd146d5d24ad8fdb36bbb9e0361b59afa0c4f6f2300e30f1288a1d5a17b3638c5fc571043aeec59183d62a528481e6a4b2176e9a33e1f5a605d3dbe16ca37c56c205519c4bfb66e3b557030982b45c8bea83966a044c86}
\pessHexLine{8d8057e708a858e16eb7b538e0f779ec442fd4bce04d7cbae93b192b2a069b6c9575aeadfcd01680846f955274d5c52b7d42c90db9d6502dc79679a070aaf5e242be2488b376eee86611bbf6a961861c16a574ea017d2fed06a6644a7462c3942e5111a5f291063d4f0aa43a77490c0f618ddf7ad7285af4c651641ace0b6e1b0be512a44d786f08e2c426b4abbcbd42882353c755dbf61ce5e208ceda1755b4}
\pessHexLine{55123daa0f14d1c879180d707a7c8a2ae609bb6013a702db5e28500b4130071b1b1cb1d7e5813c2ee16dc5ad9468d0123bbc28412bdd70745872a3abbeab8c6b8f584b8318d82614a615c9faee82fcfdc77673fb3869d2f8c634e28ac69bb85b61bead26b13357856182182872fb6b09ed1ccd7a89b6faecc5165bf6bfde6cf2a7f737b7affeebdbb7b73ff7b99c598471589016d0084f8c9aa392367ca76aad}
\pessHexLine{6e45d03726c1dedba6076a1b8fcdf088704d28c7ebfaece33f69993e754558b054b72b239ccab576cce86305230ab8f10e44d56e46b42a4244b821d9c332c236c3b9fffafcd38f56a3bf9e38c7ea81fa23b4d045e395f88730751c871d555b38fc1aa79f144dc9c19131aae35ee4bc3250fc19df9de381bfbb79f3edc97d8eea9ad30f12e8d5edd677e7db6aa2f16d2dd115a6712c4d23c2c71c1572fc80ea81}
\pessHexLine{e30254b0e6d707934f9ef7134279a8269ecb9e59fbbb32b322bad2eae84a2c29e8318a29575521664db77e5a21b7ac6488649c454a590cb35df0ec575ffff8e33ae9afa81003abbddd8549933678c90177676c063af61bdd46c5220ec56571d557b555f57baf5cf216b1ba24846fdbcd89f08f72ad1348f46670a7c9f085f1c29fb5c20e9a67e068a5daeae450434b7d87cd8db0d2d0d27fbae7077076ae8026}
\pessHexLine{746f7122afb62aca881b656c3dc5e887d7e728ca6742a4ddf892a9b82a3b8809cc14c6f0e3d9afff70537d4221b1abee65b41f0b1ae19da5adda8e2bb3f2c898099f0bbde8946bdcde2533c4171dfdd0d1a5f21925b1e3f9e2251fa7f19f1af6428c7d1bcb1312e2b5432c2c875a848a96aa7b5599111fab9c3f03e1e3e8ad84a01d913b03eccf7afcef6efebae6432980e0e8c09c08748167bc1328ad34f73a}
\pessHexLine{8572e0be3e04cb1b17637881ed586ca69174171b53e92f7ceec7a9a09323c793413c1c3292e38a1fabacec82a031408b6be6a9b423081ed6a423c16ce63cb2a55b7fcfd95dfcf5bb955f0be530a57b229e8283f034ddc78d6ca67ee2a0f7c26d8fb89b50bbd87a10681cda86c9b31d0b92d256ec5a9fccf5fdd2788ef9a4570f465fb09d0bbb32b8bc7b657c7a060c878a10592d42e3b1afd0b659dc86092fd1}
\pessHexLine{0baf0a4007664659f4b2101e48e90728ea64ee7f663afec97a212a2de1833cd1e92e29a230a87735b0eac4512b4455bf2e805a3fff5584fe6ee68775b8f39d9efb0e6ef6b2554aee821698c863986e8ad1c77782e9154307c6713bb451bf5319c96f548841e966fe46cffd4f1efe1b2e5f6fee8d5bbffbf1eeed5fd61bac5cf58cff7b1fda0f6f27ffef37371f1b4adbed5727ffcc57fbeeed0f5fb5afee41ea}
\pessHexLine{7ff9a1bd1fdfaff9d568faafaff6dbdb5b7a88bfea7ffb6a7fb8d53f78fbf6dd87bbf5d5ddfaf1b6fdede34fbfefd6bbef6ffff6ddfd1fbba61e677ffaa5bbf5e1dd9a0a6cfde5e6ed8777dfbdbf6b6fde1d60e8bbfb277e773c917fc214f7f33fd43fdcdcbeffee07d6f0faee4dfb61bdd3eff8dfc7afead7bf7ed36eff46757bfda1ff702344f1f6cd6f8e5ffb3fbc95bffbcfbffb7f504b03041400000008}
\pessHexLine{0000002100e98b1575689b0000d9da01001e0000004d4f44554c41525f395f32355f564552494649434154494f4e2e6a736f6eacbddb921cc99125f83e5f01e1d3ae08076df74bef535dc91a164810009b23b3dd526257209a890c4c646415302dfbef7b8e4764c6cdc3dd33c1ee625665babaabbb99a9ea39666a6afff5df5ebcf8dd366ddeb7edeffef5c5ef5eadebfd4ddafc7dbdb9db7e97eedaef7ecfeb}
\pessHexLine{372dddf2eacff8f78bffebd7b6b95bad6f5f9897dabe14bf7f91361f9df9efe9d3a79bf6df6bdafcb6ba55e6a5e395b2fef871b57dd1b22ba967afa2682157db55d4de2a55430dc2741bba5039f5f2fb176f1a54ddb5ff7ba7f663da7eb859656ab62e096183b52d49df4416117779dd4a10323569f097249d8ffbf75d9774f3cb477e4bbbfb056ff16975d3ea2f7db3fef8cbddfa7e531a9ee9c6443fb4f28f}
\pessHexLine{5671d54b3f5cdfdd9cb6f8e05f3e6dd6bfb6db743bdcfe5fb8ca775c57fef6bbd56dd9b48fed769b6efef5c5a6dddfb5fa629dffb395eddd8bdf56db0f2fd06aabbec25ff155e5c3eaf6fd8bdd9bbcf890ee3eb4bb17e9b6e2be7cbfbad9bed87e68abcd8bf221ddbec70ddb4dbabd5b6d57bfb617b57d6ab7155aee860f85fe9d2abc5afb75b5bebffb65d33ead37dbfd57fe32e81abe463eca0f2af65ffccb}
\pessHexLine{6dfad8ee20f0ff0e5771fd8fabbbed7ab342a3bcfce976dbdeb7cdf7edf6aefd98569b1f3eb772cf86d8eb1e95a6e0abb49a9479853ebedfb43affd0fd701c5e0163f21f53423faf7f3b15b918cbc385ffd837c43fdae6b6ddb0bd6ed2975feecafad3d08fffb95edd6e5fac3775759b365f5ea0b53f0d7f61f7a41b8e16a87d516ed6fc82bbdfbf40bfdfdc57762786465de3ab5e6098b0df5fec0715d5fe7f}
\pessHexLine{c3584a9f57188009e2db439bffeef50f6fdfbe3c7fd79778d82fdbf52ff81704f1c44fedf3f6f72fbebb497777c347970feb5569bf7ff1d7fbf5f6257afbb6fec7bfdf1e3f6adf1c2f3f617cb5673ee3b1ddff494ff9b07affe117f887bbaf7e12eedc2458367dd1331ff67ad3faeaf3eeeb300ad2a6fd72f7a995af7f1aec16eeb4fe525b5973641c3f71c9fdc37ded975fd3cd7dfbfab7d93fadacefb68b5e}
\pessHexLine{84377d7b5f110f5ede4117bee337fce509efc1f13e18d9a9891d06fccfeb5461262a28a3e0d10a940efef5ee051df40b6fecb909fd3f2f826730f904b97c033778ffe9062fb06df494b0b98f77ff7efba741d98b9db2179ff08af4c0b77b350f0f1c57b757f3f2df6f77b7d39cbf7930f6efa0777d4b9f7b72f936dd7cb95bddbdfc2e6d365fbe477397d5765c60cdd0b06d8f0f5c26b5eb8365b2dfad371b7c}
\pessHexLine{1d3eea4d4b75e93df7f0c69b1f378c004fba65a1f4f7afbf45a459f83683653f41f4c7d5edeaeec3b21b1e43cc32f187e8f434e9ef1020561543f269b7bd69830ffbb2ecaebf6c56ef11976e9649ffed16c0e11fa3b2fb40fc478c969bd56d9b186b679218696d89dcdbede6be6cef9709bffb8050fa617d65acec85ffd4be4c5dfe79d5273fe075db7cbcdfa6abc3602ff626d5d5fd1d7de094d4db8f8002d4}
\pessHexLine{b848f0f54dba9d157a0be43b58f0dda4e89266fdb7d51dbde48fe9e3eae6cb02c1bfafeaf6c389da2370f5ed6ab3fd50d39799cbdfdcbcc75fb61f3ecec87dbbba9d93b8188b2342dfd1684e4d7444ea8fe9d4458c88fc747bb725a09f117bbd599d79c911a13730bedbf3013622f7b6a4399177abb69913d9ac4e1dc191cc832bb8f0aad764be65ecbe5b22f9367d04cf9b155d0d63396dbecc084e36ec21ac}
\pessHexLine{7d534abb9b177b73e6ef8e8486977f03fab45d4d74d1e1bdbfa975735de5416e1889e97d9b157c0b4f7f5b87ef9d95855bb9da1b7bdb7d8c373fa72febfbed42e1b1703321fe167c98c8685afc91202e149bb4f0aba473a1fcebf5cd97dbf5c7ebb6717ec39bfb258ffe09acfbf35587732cf9aa7d5ccf35f06e302e52fcb66def3fcdc86dd26f03349b161b9a7eb5bd9b971a10efdd6abed50f1db4decc4b72}
\pessHexLine{5a605e6a0ce38c4bbedeacdf03bdce0bbe6dfffbbe5d77f20f928094dbf95ed9899d07fe4bb9476cc5299876b750f8befca36d170a4f79f733516295854f7d95eefeb1507459573d48bf4e956c78a130fc649a33a307e1655eed119a0e116c66bcfe74fbe97e3bdfc93f93e9d3feee16c8cd0ead416a99cffd79fddb1247f3403396b8dce359b9e5920bfdf3f12dff83136acbc5dfad16d8c4c30d4f78f653da}
\pessHexLine{ef9c565f979c007717924b3afa2ffb99c8bf60807f987d8b078bfc6e7d37d7620fa24b9ae13567ff160912de1085cd28ffeb7dbaddde7f9cb588bddcb2a6a25ee0caed667d332f48a39d975a34f6f0156fda6ec2fd09924b4cf258fefb611e6fb3fc861f6eef3f029a6edb536ef9b5ddac3f3de18e9fd7eb7fcce19363f96521e3f88e79d33b965e38528eee78d7361f9ff646ef36a93c45c166168cc26970e6}
\pessHexLine{758a873f4a6e882796d8e2801c17097e586fb60bfdf8204b27bb406c595f0ca2f39176379302083107c27782c3fcf702c18586bb939df3566ff1258b1a1cbfa7a591fe5dfad496f88a9dabfa66b3495fe6043f3630c6252f4a1efacda6dda659b1ddaad5f5167a9536ff80595cb7e5fdeac3f4d56f37e9b67cf8f9aae7de8b31fa4d4b3c2e242d14fbe92fd382fbc5b669a13f27aee14ecb3c46e509147eb2c6}
\pessHexLine{b34466fed50e8b3e57e476ef3ed17f7f5ef3e2cc90ded9ef146f3992f806307dd5bfcc0bfe70bb5b675b20f979621ae9f5ead7f57672a2e94862e6e50e821363f148ea87cfa92c10bb9cd21d979ba27b4762afaf23fd23a969be3408fe9c72bbb9aa90987052024e7855efa727211f642609f25e68b2994e646666ef4e64a786ed5e709ae2ee85fe7a7f9daabe5db1ada75b7c884533386ab7a4306d8c8031b5}
\pessHexLine{ad7bbf7af9fe964bacf5b2ebce08f5c8a5c788707ced3cc7e1f8dab002fdcd4f7ff866584468db5519bb7ae94177571e161fae4c5ced8468b1dbfbdab8fc7cd6493b81dbf737edbbd5a6dcafb63fdd32b1e052d3b7abdb3f7ec99b55fd36611cded65981517c712ab940e46d4b9bf261ecfa0399dcb1833109c6f011ee707cf96c69edf81202481d56da6705263f0304f6e1faa595ef84d66b66997dc71fa784}
\pessHexLine{e2e4f22e95ebf24b8655f8f3c5c9dd95876c05de0b2ffbdd90b3302bf61a7efbd3667d1e0dce65778942db3629b4698f33ea7372ebdbbb61896f6c049f487e9fb66942e24bb959959109d253b1efdb5dd9ac3e51db3b26993175ecbaf403a19c7cb79daf1c9b913b935b7d866bb9608fa742bb9c8e658db2939d57bc935bf0b97fd9c064c61cc5b1c430b467db79fead1e1676d3cd84071c8ce3dbd5f6878fb9}
\pessHexLine{d5511ff6ddba7566a2b4dbedfea5dea6dea6c478fd82d0ee85064380beb7f49c57afd39ef76b56d7653e4f3fe3027a1e5f1d5f4c3c96381a99e778eb44ec81e35ef1417bb19dcf1de6bca645aebbbc13b12bde7b2ff3e0c14709f8b1203cedde218df7fc20f466f5fec3f67c19f45860f732b3ca76cceffa483c488d058fa3cbd703c898d06c8b527aba3d2931cca48c086cda23543823918f02c3421afe32e1}
\pessHexLine{2020f5437ddf462f5c42cfb34bd3ceec51ec6fb7abbede7c1c95789d36dbd5d5fb1faf7ef7e16cbded52e4edb67d1a97d800abd1ae2e99d5a3cc435f4d8da583d4e5e4d65e842965f5783d7dd47e779df2cdfd76fd316d4755ed24e0adbe816b1c85894732dfc22cdf4f4a5cf3577b81f5e7a96bdf7cfa34060e1f2426bf7117baaf5efe1eb87f7b77f5f2448fed041e62d64c0bd085b4cde48b3ef4ec5581bf}
\pessHexLine{373aa336d20e3b7492aec4b0e1ea9b56af19c9fefae4b8dacd203c18fbb723867021717d1c5f88befef06588daf392e3a1f5546cb495cf44c607c5a9d08c119d0b33676656e80e1d392bf6c36d7db7fe6164c09f892d6ce01f57f92cc9744c68bdf92d6de654fe787f33d7496381e054e2d5eaf379cadd88149c6a42b09c7ff3431c5fd04db4c3a5ed46d9bf60bcddb405826daee9deb4ff6c6581d6dd64c5d2}
\pessHexLine{771ca4c7acfe548c93de73229bd51591abd6be0776e72958a302d791c891e432a1fbc9d779fbe9aa87d8cf037db75edd5ed1b09bf49f10f8fb07f0e6f171363800c6c27130fc787d144deeae1e31d2ab1aa6e74b4664261af5487899d415a8b813d921cf71ea769078db3e2684b3723721338e3777b3cd3fe23557233316bbabd0df5723063b458f8faee1e7e475bedc75d33c13bcd61683d8e572d1e1da237c}
\pessHexLine{9f50b56b852b636d7ff5076e79199f5ff8435bc3b96e56654286e9beafd61fcf776aecaeed46d854947f1419b7c8dde5c364c8cc73e6aeef72d2b6ab1110f1536de966640e78777137c13a9a6f7d2c40ec3d36013cc83cccab2c62c50b26617622fb14db6b76b91702805f5d7b02d72dc682c3eeea6ef67737b53dda453bb14100207cf2734613e987eb3f43c7bb946f26be64d8c0b45bae1f945c0830d37166}
\pessHexLine{bef3150d87bb0d3e4f5c1a66352fafef1743d79faf76f0e342e88ef3cf88edd9dedbf5cdaf23236ed7ecbb49dceba3fa586a020aedc41ea662c7a2c689c4d5377f903a9a5a9d90997bed63a27a3721333eec0ed7af9091bdc0096fb926f5e34d7aff2ebd1f9f7dda89fc31d5f4710cfbee2e0fa9cad7e60f1e44061f31d72c3b53d92dba5f7de1bd598f4d479f089caf9e5d482c7b9bb9f6dbd9e6dcb37652d7}
\pessHexLine{56798e6596e97bbbbd3e00ffccb9c9559919ca0f52e3947a27330c8a3f5cd7f48817af9ad55e626a1cef45c689eb5e6440556f5abfb9c2108e3c35bcd45c673cc84dbed520333e4d7c2431a7ea7fb5cd7aeabd6132e966f57f5a7dc41b9732bb8e1a560baff8f66391eb571f6757c7fb6b27f5ddcdead3a7b190f870fd30937f4de42f9f1a2cb84ebfeb9bf57a7bf5e2f53582478161cc4cd8ca5e0e3f26aefe}
\pessHexLine{effb043f8c37b92ab14b9cbab83c4c68a69b616e6c7ce26ee074e7fbc14eaf8c76c3e3d59f575357dfaedac88423e26a4e7975c359943292993a08ed535c4fd6be475fe5203873f9df30bad79b49a1217b85907dcc0a1e848ed6c32765aece391e0b31c3e86ed4c01fa43e7ddaac3faf3e4ed288bdecb01036f36adfad6fd0f0c38ad0b03dec766c25f75176401b97c93f2342d780f95eea87cd667dfde2e75d}
\pessHexLine{b2cfcce7ede9d07e65e8e3986def25af4281fdf57d349c7aa7c70dcc0fed3523c8d7997ce0ced32e78f99de05f7f7c372df0f6c3d9d6de13919d6398c2c2a792fb5e9c91dab5db8cd0cc48988bfb6762e3817f2fb4cb619b1d380340b8e2e81f4486521793863fd1236fd6bb2dd44c28b99e6a73263cfbda430fcf98f3ae7de68408c35e8dc7edbdc81e185fe13a9ceb7a58ac9f9a12a1dcdf57b775fddbe8a5}
\pessHexLine{567724fffa22e29ba16576d92637edf3c8f5df06b779fd057efbee03fab16cdb664ae6000f46e3c1a9c8c4831ef1d084ccce686605aea30988ecad61e2d215547510b832fe0f025398e92035f11d139738687e5eff369e38b2bf7e258bed713d756413c64e801f36054d770e8960e8768c7bef60fb15103d9717f080f957649757ae8ef7ea61a68bf9a663cb2d6f57ef6f5bfd76b53de4538d6693ece4fed426}
\pessHexLine{4d73273471ffe4cdb0d55143e185e365ea4b81ed80f4b65f7674f95a2b3f487dbf0218da8e4c4d3f4a5c9b377e14b89a9ff428f1bab59b69812bb3cf8f028fabb097a36998231bda7274aae2f4f275667090bbd2258f027b073e2b40977abf6db3720bdee9caf2c1aeb0caf4dcfa416657aa6664bded2072eddb4fb370aef88d53a1658fbad696a7526fdf7e732e81c7affbcbeb76b0bb3ebe82bbbbb69f7b3a}
\pessHexLine{bef8c0006edebf3c145bdaa78d0ed9c7630c63fca641b255dcbce544099e92ee4e3de5d2fbfe29daf7a4ef867f030d4160a85ff794fd54edd73d64982a79c623be5f6db65f5e8e10d927dd3f9a11b6f0095ccf7f7d832873ce2b9e73ffcb3f9c27e42e7c0a7fbefdd49e33acfe7a9f575b4e1b5ca4282d7cc09bc609aa0bfcbef8ee119fb7f0deb7bfa54fcfb8edefab4dfb9a2ea34b7a39ac3e41fc7fae375f}
\pessHexLine{f188c7f1ffcc2f397bccd7bcccb01670c16c9ff2884763fccffbdbf2cce130fea097dfb122d2cd4dfae73e7524323dfd819cc07dd7ee9edd6a7fb96dffb4867b7cd665099e673de6d5fdcd76f57cef7afab0afb1f4d327bdbdcfbb0f7cf6a3bec2509ededf235304e33750cb2bdc72f37274317df14d2fbfa9ff795e75e2c9373fa5bfc61e73a5bcdddc034648c6f55bee5e5e4b0298b967ef300726f04f7ac6}
\pessHexLine{e8be9ba73c625815d9ae37cfbd7f2c05f449f72f0f89e30f1890c49bf67e75b76dcffe8ad1e4a6a9073cb5d906354fbde9ed8a733cc307c2acb7e76b4693b72e0aed07d9e70ca5e1be81193ce98e27b7026f7aea301b6e7ae2d0f8535be2da9f8a5c4fe5973bc9b3fbc8df9efc764f68ebb31b9f609667773ec194ceee3c9fab3ab969333401daaf947d5afdcb1f7e9d7abf911bfeb4ba7d92828758f47a3d01}
\pessHexLine{4446ee7bfbe12c6d77f48643f9e821063d41fe32b979d10dc3bc5f3a4ff69ab9f5df587d7b5e7ee74fe7c7dbc30ddfb74fdb0fbb1ebc28d93775c3e74ff3cfa6079899ef38115dd6fc83e8c3f7fdf92ca7e8fa1df386342e4ef2b1be9d7479d76e5c022caedcfbfd2abd5fdf3e5de712d87572ebdf6e57dbb369b359e159df397ad3735fede5c81cffe84d3b52f072642a7181f8cbd13dac4fba7171b35c7dc0}
\pessHexLine{9572014f7bc8e2a173f5098b9dc7d913deb41b829067b4e163b1e9e537e6d5e2865eee6e5fa5cd45158b71c145ae6aefee9f24bcdc4fcd02aa07c161157aa123dec91ef2ce16def07a49ebbe6bb7770b46d54e6ce1fbee85bf6b9bed709acdd21b5eb56daa6739a2a3f27b2f34c7e2c7c517bb84f1db76c1f6b937cf33f82b0fd82d353cefae97af56b52ec0445337c30cc1b13e3ff3199765a89e7cf3d7bdc0}
\pessHexLine{dbfbdebff2e6af7b818bdd3f4bee7d125a39bbf7e796fa53ef992592d7ee5bec1fafddb83c425e7dc2dc24c0ec035ea5b2593ff9fe256b2df3b7bebc5cb77dea139edd096f605eb75f79e7f31ddb58ddedd1fbb846345270ff48f6a7dbabc1e09148dfbd7cf5cddf5eeeb6ffa3d1feb0aab7ed0b8cf4c79bd5a7e7dd3b240b6e567757fb7ff1fd2fc78b693ceb5153cb96cb9f32d7ab0b9e743335b266ee9f5c}
\pessHexLine{3399b9f7a15662ef77ed998f18cad63d7f607c65e34d2dc02fb9f5ab06f5ee095f3188760f7856ebfff1cddbc744889f1e4e4c7cce3386ea15cf1b4447f74f2f492e78c073c7011f71b1b9ef29f7bdbcacdff1a4dbe722cafc13befad35f9e579f79d2cddc4ff0ecee7fb6f3dadd7c91d3f3354379ea715fd7c887077fd5f70eabc0d3cbd253b73f7eccd70c39569cfe9afb1f16b3bfe2d601a97ccdfdcff1b8}
\pessHexLine{270ff89ac1f0a695fbcd8660ec62c7f2539e70372ce53c17ca9c3ee6b9ed7178c2d78c88c3539ee9862ef6992dbcef7a65b5050f78f7ee4fcf8a1bc37de3fba016defd9cdee27dcff2d1c38d3c98f99b297e3c75378fcbe837a7db339e782b19587ddebb7fcd9dcfb371defbf63e6fb923e4792df6b7db729938bdf0deffc929c1f372734fb8f7ed36bd5ffac94396d4eef8573ee29b52ee3f820d6cdb233379}
\pessHexLine{58401a9efa4f7be8662251e6c94fdb45d3d7f7771feafab7db7fd2531f26a8ff590db9abb4f14f6cc4dd1eaea77884f947fe335f8fcf7a6a5059f6d4055df2d71fdfbd1cdb39342ffd14a7c1fb5ea5ed87f6314de42a5cbf81e9796fda45d98465f70ec9403f26ee4e5ea87972ea6c54f621a56d724677fcce9172104beff97aad2fbfe2d627f6fffeee67287ca2a2b96ca133f1cb2db073b2fb19f8e9e9e1f1}
\pessHexLine{3b9fd161fb3b7f6e43fdf8e7287d86b63faf99d2f58c1b7767763de3bee774da11bf78e26d4f1a508f773dc1504fef598c47476e7d4663be4bab9be981f2b7edea66a86effc8b367d2d2871b0e794ab35462277fb9cdf85ce44730ecab78f948626f7353797957a45f5e96c55d70d3f92125576f99894bc7c2c39e94d9fc98e10e78be8775be654dcd1b86aa7853cb8223920fb3da4710e219370f49f3cf7ac2}
\pessHexLine{3023fe72625af9fa4d13098cc34dfb834f0efbe87ef7df5ebcf88fdfe3c7efee3e2465ddeffef5c57fe137fcfe7044f9bf0c2cf7fbc67ddadb972cf70199dfb9e88cefc6aaa89bc9b2445ba596a5c8227cd2a54bd34a8ba998aa63322ea7667b4a263ae764ab4afeeef7675a2e8e5fe5aedd4775c2b5821b9dccaa29299233d6889cab2a25695d8d8482de4ce9ce8a98b2806cd65d67299acbb5e83975c302d8}
\pessHexLine{8332238a57229a60aa48d645e37cca2109a9734a3e898a7f19e96c6d3267237c68cda5d85c372e15a9d49cb2c78a778f1abbb63285585a7046e383a2844adb650f4e679d54aadec7e2a2b65dbb64d1a84607216c8d4195a6c39cc6771f36edeec3faa63e6a4cddb9206c6a52c81873b2d6e62a6a2f5d84d2726fba26b4b752cdd8dcd184c618e752f0bd40a38dd734fe0938fb4187ea5e582f756dcd6be96db2}
\pessHexLine{2977db4dcf01dde65bcc1e8f733ec4ec52ca0dcdd96592a27a1d94ac573b8db5091f9560ac955c826a5d7451946dd0ea8556de0aeda24cb1607884e682ac4ee3f5ad89317a839729d9b7daaf2939724a8fbab272d2e8965546575b8c44b47e314d255f926d129da18c6bd6e3d39a70aad85cbc16aa49b4a2ebf6ea07b1c2e0fd1de7d11f55d982318c8118031e117d8f46a95e5a0a4544e94532a9589d83b431}
\pessHexLine{a33f9228012fd77ad74518539cbba66a60926cc0136d2d27a85005e3ac37766f2829ca8a8feb68bbacb4b656d61a3d8645d03dc08085efd27574276c5c4e6a038d3b34a1b030dd56e00be01894abc6e4ea0b3fad382b6175124fb6c1896062f2a286e46c29955e257a69cba4a6c764babb477d156e49381b7d0ad529fc97482588686d693e68054b0ed117a7953431d4a4f17621f9205b28bdc766afeabbb061}
\pessHexLine{1f5480b390304738874005be5623d0504698a2342c3a5838ad52b3405bdaa2bdd70a3e4ac7904cbda6e9df5677ab7cb33f8ce0515b8cca6bb48fc0c88821c39c5281b5c2f3f9a8530cd2f40857845711014e133eab9b96ba5539f8028399d1b62b9f78181fcd96a494c8a14b0bf3941c1f2dd6ee5487e7b0027d6ab510b9575c87bbe238f1fc4a6f3dfcd4a3b6fbbada9e1f3e75882926675d65d41dfabc71c1}
\pessHexLine{85669d80d329d24aaf0ada2b34038dbe04f8458537815784c1c3148b7e1c8587a3b3fee55b20b90f351ddaad88925d40a010d566e34395e87863b41112ae3744d1e86e5b74160d9972ce2ae06b95d2b166b8b038a1e3b005ecf1833adc38ba43558d815de0097a8467f512ae1cfe2d088c11387d0f3144522f4286a9c307ca0c4b6b5e4c2803103af40ee2219c5f300a4e835695e171d109a61a0fef2a4a8fda}
\pessHexLine{69f8e06ce1ff9ab44a28f85bd17b30f0fc7e4acd691896d18a8eeeb0215b136a17cae822e1f9f849b2e3cb7a447c54be795774ec59c03bca6c33027182de094dc3f96fed10a072d22637982be0057c4e6de8205f3acc3235657aea5e26559484da6e43545ad013876a9c41439b36a18a65e20ef1a329ad1cfa1ee3adc5d89a49a6c1032198c0fc45f0b9c0a187dc10534ac17829d1475380792a141b33a1e7a7}
\pessHexLine{61a774390c707475ebbe4af4b6370044d1251961952ab68c20583542a0d018e8451ae5abd5b0328cee685b806f4a53e361a87f77e4f69ab03a685fe8d8e063528c05fd208501a890a214954cefa5e8263b7a27965ee1e6ad406775f8133ba1e94ddbb286cc5158d4f07b706a122009ddac4d8b5e6b20c2a0221c5297c1f69a0c027013b1a2d73014d069858d8a1053f284329ee17df0b07026b1aa28a3136817}
\pessHexLine{fc4700bc4b417a38bfa88c4922c31fc129f96c10807b061415ad032521e2b429fff06ed53687a127818410001000a375186edea095e04e03dea0bb0effeabd04088333973aa49e8b94529b1a80146150537a7802f1c13fc06ff9287a01086bb6025955a10d3c3b22bf456447d4d2d2c28a325c93eebd1ac0258c46bc49b77ef483c05acb063d3414793d44ddd2e1ca609bd90242fa8441a51d90458e703df87b}
\pessHexLine{c9128141220c7ab49bc9401230e8161128a30ac2cc29da157a3a04a76e60f38dd0a1c08fc1cd34c01644242d026c8b9d233318026011025346d3f6ae74d15aa1a7aaac73ea76d5950efa8c41439289c0f3205604508384370f012d88081be0b184ab21036dc00bf6546dad1a180676075fe9c494bec7fa2a076d1800a2c3f9d5844195bd465c27ba802d61c8640ddc091bb04097a1d864606b80d301c3139d0b}
\pessHexLine{9b7013daceac3823fa4960c95a113000f75287b7d688c1183840475d09f8dc0c6b9231e3d9393820695d2c984aab4ec6514dc3d2233e695762f128c46bc0e11484439875b1c117556f2de27843f4ed0634c020087695046036cd3602963923418c80a3daa42e56623b721712c4d16258814501fd650d621115021270608f36039fd784980e479810ce342801cca1254d8893c6da6f5feffc53db1da674603909}
\pessHexLine{6f9f04a84ec6986eca4a1842ac3581f1e073044620f118877c92c045f0b368cb9880a442049c1f53f53820f6699207120767e41af80e106555f0423906f41a282f6c00d60d6c84a0ac05c151ef2d223e4a84e91e448846aa3aa9ece178d403b92a250293941a11e82d06320c092d848108aa20705521a2c1d3e668f04a00810503c354b02fb0b9deeca4b6b7adac6f77a76f1cbc2fb057253643eccdc9c106e0}
\pessHexLine{9b4c87e1c900ea8b5e0364ea705f513008180dd40da06921087f2de5a442ce5bdc1d4f2e604c1781d8611c407f045b80cf4220910aad189c0a1c2cb1c34f57a05b8f28eac1d9017d84714a8fa87aa8c5ff50a27cbf41e6d163850cda2411e0417f1ae086244232d08a7e0282ad017f83c3aa80f0f0cf06d800c8dba784b650f8cb028d0fc50c0f16d7010a81f702223bb8a885b324b6b1125e2260e00b5801fa}
\pessHexLine{1658a022d084ec25006b4564450c801996053a1f2a5e1ec66884cf85dff00e21391b001f200ec7591c912afe86f8a9bd6b8022c5a82880ed80f5008200ff4d07e8bbae7330c11fd3ea1046312205693e0cc219e385152ec0e82388f0105ab504dcf1887a88b1099fa880b9b51fba1eba5d5fa0eb0c9e36ed3a3c6111191f015418c0553036747100d6e8bd085f00f05bad941eb60183693e83fba2239c73a52d}
\pessHexLine{d0f85866ec80896b20d6f60e3401ac0c83151d088e8137b18c331e266abb86e3928d8da0c16f419c107101d6eda2cf7cbdbef972bbfe780c1d0c7aa4c14ec0ebb4cb303a1bc085409540d10bae718cb884e6846e01d81ae079244618585980b1ca055adfdc1f3ed248e0028100809109b2c9e90c104b346582b78ba981c002fe6803ee1c0d1a3bd461e2037aa5d2b6cc7de45028ff08fc83002ae34dcff83438}
\pessHexLine{7f05ce81866b4e38c919911eba43708a3e58b4b14453eb164dadb661088be0ca8cbae32f23a40765453fc1a515efb2d2086b40c21edd956daa08aa5226038c99e1661a865730a403f8f89eb49a51f5b66def3f1d94a90013f09a03bdb08140900df0415099a036d5ae2d28553229834681e782074af496ebe02608eb13ca36ac1f7a7f7b34310698e31051c136349c07bc31c8752d805f18f206fe0cdd121a98}
\pessHexLine{363eb0031445f876509358104434dee9baaec1f256db23b6513c89334ccc55e0b06035fb0164075e2c0be18541388ce033b0092d15a24602a2808bc57811182bd3aa8ef6861e023bba3d07d26b01488960070fd592af3103e919c0128030504378b140b206380be7035c638b2968643dad7167e4eb832b839748491258c18211762398134806fe9215fe9d815f0261994060caba614c250c147c733312eeb64d}
\pessHexLine{abe319258faaf018055884db6d8a0881ae20cc752d0c0269810b2390771ee403f68d66078e6f70388aa0434580df69550f87951fbc97ac26c34cbd52208388e5a0b42257101283c8047a86060683b2bd390c52139c067713f81b462910e68cba7d56f7615613844d2294e48048068a65414a0de899d3e0f8e8337a283c1f1f0a3516845c5210060f7bab35ce0c94874d2e87518266b4cec037e6486322474d20}
\pessHexLine{8c16211bdf2262b2f0de5089ce05088c19e0b0e3b392726865eb26d4ad6e57db133f02fb9225700e1030c566094ed00c422a3082abe022e8500c1465e08ec14de03f4d0255c5f8700e2e32b5395d27f3b5a580d7a8640527871148802a3dfc223ec129b87a59c0b72497611c225082ac705ec114b488192161c21d3faebfb024ea1115292030396845fe8e5012a49618264068a0213042c4f18cf6833b23f500}
\pessHexLine{c9d2080e22e1c3ac6a25b7b240e33d0f503b06810d769b10e2a04b71ae245730a10ab2800f14b1c31c2327eda4f36ef040f03f956b43d2007284798da71c99584f3770f99003c2340c1c6e1e8d05ce01386f127832dc22c610da19b8da148d4f85e706cc2f70707e5e1fa7dd0fdf978a285110fcc88426d4800ce025c2f608209111c564c11b38c4f10acce40c46510057e0e2536eaaab797dafd2dd3f0efa94}
\pessHexLine{c3688f80730acd48ec8e0e8a7892f6015e2622da81e81500288f680aad490b7cb9ceb8012618cdbcbe0be7823100ec1a5b86077185f4c465a76c806e8c7c2840e089e063e8b40c4e8890085803feec6b2fc0fd0b54ee4f2e3d3818e0ac26a276c021d924170bd00e068b0f51a1a7d08b96df56403a313ad11a3aa00b3a022e86b7a90b0c83a4e8783640020f0889c8000c06f658653402e8d66a045660f7e4f1}
\pessHexLine{5b8e4af46c0bccb0e23f3a6cd4358c1a58689cd778411c12ac506b588705c0ccbdc0831ab83095536d205ff078a6a3b589bba50ba2839346db800c5d281a0e615ee5be9efe61ec24ada9aad7227475ec4859e00f809d00c360800cc6f067e0d47080207bc527b0503855cd002dae6bfce9f6d3fde95a14c82c5a2902a98301a944c7028f09f0e03df8328cc4c31a1af89213c5803909892185f00c3416141ae4}
\pessHexLine{baae9fd3e67d23503a1885ecf0d8c157e205e822fc1aa6fc4d444fc2d654ae1eee5963ac0061e4e0e0f00a50293c78c54f3fa3ec3840c488e6cf1184aa7b785304709f61eac0d3b1ab823182782f640c5c6f6db8eec94e3cba122f8578e166545d503d44a0d2c1ec10482bbe4d76c476342930048042e4321fa085c7f7670bcbb40dcca882042368810ba73e617c0fe7549cb1af209bc5e04f4081b0a9e48a84}
\pessHexLine{cd7bc452d896520498aa39103d524a2053988d4e5c2db370adb54f71e8078527f43205ad1dc20c4228d736805b8224202f883a5df50e13f7455480b2d0101f01a400068102c0d88103a74cfd58dd25df83cf24aa901154d9795072604fce463345c1ca065c0dd404788baf16d5b4060a032097934267204ad7657affc750c8e0d1ad61280033a3654de2222d003d60a7d519d81e1fedd0e019f14885816a9284}
\pessHexLine{8170c2b3690164d7745aa6737784e9c138342c1cdf48de500cc23a46bc4b465ae0090051b02ec2f7e6c01980489baf8d8b9984d84a8652729bd77afa95832526306800084028805e50589ff1cd8051a13215c118b05b984bea91b3c7a68041497877874eb1f3fab81be030bbeaa5cd2522a863c0025364fe9fe4ac1cfc987400a12e0376081b60a01852168414fe2794887743bc9c5777b27a2111c1434b2173}
\pessHexLine{ca59a6a848e90072c900f14fc0c004f5849313f043c0c6e0eba6415b4177f7494e7b5077e60200c7a2842108130c3a07ed87418af1e1d0b2da806083e60277788761093e9be0f98cb68824ae27f0d109950f67977387c687e3468d96cfa04dcbc6d418a1549070e6182d30531d45ea156d198de7fabb5000b040c4a2a0691a62a89d52b943173c14e0304643eac3584088459cef78322030b33f742ff03cd580}
\pessHexLine{f62920bb9a9ce7ba8071421bc07f8da640bc9f2082bbb387d3ed1184025f88804a4d202e687c8077060e1b5c1dc41a90cc387c4e4c01fca2356d1a9015105b06a442ec2272beaeeca110fe71bc4834830e340fc729c048d0722064b256605417ace117cad2058885820528608c583b53a18a0e4dcf2abb182e24ab152eab00992603028dae919c5372052389109b7e87b904603118945cb5e1a26505b041734e}
\pessHexLine{6864333e14687bf42e9c97f3001359436f041e92c282b1032a22f00b51011f9c92f02df03f70f0f03c70ada09d1ec0224d4d1a501bc3fce1c3f01c2e9f313dc8e0f91896a6c03bdb84500f170e46e1b200a9e16a54b5cae137aed700a022ecdb34adeadc6d7206bec162bbce8aa90a5c738289697428d819f029b898a2698201c04a1091e06e34a12a30b8999a10c4f0784cd33dcaa829a5f59e494600e10180}
\pessHexLine{039027867bb3f0895232dfc0ab8e8be01a60d1b577a252444e0f5cecf5327567b13e5af0a22495b25c9917c6e02d7234d57aa7b83a100dc29d3482cb541e5d0b775338a3cf492f6b7558a694671bd523188a0ff3e0b6b6c604ab42444598efdd588d10d0616660f1ad494429c0b76200d732402abc9f0218e56cfd32ad3fdcf2d819ee1b390442c75513ed38bd455c6330542d2035181b90786e367155091cdf}
\pessHexLine{82225b2b41cd03a74a31547bd376a9dedd6933474b3c08bc801a1e61189110f150c1143ba212823bc0aee349541832c033cad46633d0b8605218f82bde716123ef4e9d3e5addc42855b596d01c50225acf39a0dd140ca80d983f2e71c6104603ffe731a8d0bb059e1570dd01d22d1cbd97f3504031ba72a5b81be007c7e9d1cea55bc13cb0ace0d51322b20412e81ace9cd3cf801e4665f8e328eb32b527f11f}
\pessHexLine{102e562ed865445a2051f855293c306321e12ee066e0bd06311a762ad02cd988cef97bf4b804a929cb545e7859c57c3065241038b906f1a86bc48a16b8bc7b2ec8c096d08d0827b1c20169c4176f382f2bbb6e6299da776df3f1a4815b0b1ef0146e26c20d7a4e39e7ee80e7c0050840381d07441d98d98a1f0eb6ed13c073a9e056462c1cc3c3b94307d8aa86e934105ed86d02434c05f138d88cd103de2c86}
\pessHexLine{cc1dd0287284e030ee4a004292198c11cc71b9ce938511107b181ec2220651e58442073514c39c7462bb7ab8da88d7e1f4464e4020b52ad9941505502f4fb090b71fd69bed251f28a059cdc0eec106306e0cdd2f399003a229f81dceaf01f11062028381fe8093a0d5b3c81af024d5198584c807c81a8a54864912f89f0d0d1880cb3d40a7c52384648c5105d7c8574078ad49f8ca10eeb8862fd0dc33ba2e39}
\pessHexLine{2450408643c8f0e3d1a131b580f381b7458fc510e1e6123157ed6c3dc4b908388bbeeebee2ff8b9f6bcc13dedf4b0604c723f129c9802e322dc02a994182d13d889495240a9f0e24eb4512a0cbe094018e579638851c7759a8c3b97d47a9370618b400dac39357d055aec4801766c9a9cd663c615d45db658056c01c1067cd994610aa98fa14fad869db55533b247ee19515c820c0275038880715e085880480}
\pessHexLine{690c979284d61d0688900c2fcb2c62264ab504bbd533da2e41410289514a4525255a11a40a04588708cd15d6a82368542d4e136e312902a1bb2b8f181da05b427e4ee1114ee58aa2ad9a73c141019056da98f212c3a2c08b65ae6723223a2141366ae4da355a1d00c17674799cf8b677e9d3f93e8000b7a85401e267ce33d7d1c8ab394f925a8b40c7a0a7782a022440b764b2efc0869540604918cb13ca0614}
\pessHexLine{f7cd6673942c1a0dd819bea7771890a8f80e700bef2af3b939a3dfba241f4820138cd3b609708ec66c54b00c3b656e8fc9afc72d89c082388ede51c225784030f8e2721042165f7b63960f40a2666303f1a1850b280d8763635eba1b9b4a7c9536ffe069c047618fcbec30a44c3806a0d21273d4e17de18139530ae4020318e6d939292d732b20c9958ba0ce38edc746fec3969747485a6d468b00a645446ef4}
\pessHexLine{46b38693513580a8cbe01accdc73f51bf13d565b02fd30f34b98ffebc63f64a76277a4dbcf47d85e1583589d69c340dca14a9d450c6298ce8a5e1500c56a8915826d51582604bacabcc48cb64678baae8b44f3b002082a80a7560b162d347718e48e4e00fec9e8f74c16535b34068eb261dc9504f45b4d77e41119df7c5dcdb00a71e209792fe89dc1a0ab9e133f80b1f0eaa1708e8ba9301ae4a161608aa80d}
\pessHexLine{780bd8975660138c37a0db6581ae9ffe72982408d549094cd265a6f574f8576d5201fa449826109455ca8ac80332538766c5676b448684b7d3eebab69fd7bf9d7c17ee030503ddc1cf204085840580f49289868a3c2cc11907c49260e108e151b24718ed524701c2992746de7e53ec21c38c13edc0863a18905919e5806fb8b924778147f6020c0bd01501e2a32311e50c937625714fd344673de0d6d3a51526}
\pessHexLine{3f684e8eb1cfc94000d2a5011201ccf25689cc2cc0e224337f61e45183670a8f90ac0c42669cf8b0b3380250c3fd2c0541dd230ab6180b086bc3a01832b080efc0521491466c1681381b04621b314c989a21c29ca293ee82c10066d85042ea312803a0d46c3156755f128626197b810eb8d7c84d08f047d601c2e7ec2b1a714219d59c3976dd430778b184b89e69cf09441f1c43a36f027c3c5ad7e2b3417263}
\pessHexLine{66725d2cd6eb8e180966a9fc68a6de6e509cf8be8067b3bbe1ee40a610fe483302029ee362bde2762b8b804b7c0abe819fa5d712f161025f944613f2ffbca6860be4c479118cb7cc85f3846fe806fc9f2d85d81b3a13a1bb000d074a74920edd235aa267416211b7dce8bcd40ec19c2e5a7a06750459f455b7f00a30abdc127a5c988c88616b73e02f1a01420d0b441d60862b703a39cb199e6935bbc3c90ff1}
\pessHexLine{3030f8990ee60dd4c785afd64c66c28a891cce9e4434c3d39a080fc2ec12e121a022488d0fb9ce7cd4c3a6c423d4a4e8d1a4602a9ce33a058617f72299e8047813d085ebb0aedcb8a80627a23d988a07c8ea0a782ecfa8fb7c92ffca3927577cee4c3bb2dc6c15b9c0162d971398aa223b1d20905987e20ac42dbd8ba2838b5af09cb1a1316cc93c4bb39500ccdc80e674e8da7a075505b022608430a3919bf1}
\pessHexLine{3ab7b469e04e1014304055e198147014dc896ed36ace3b0cbc5d0640572e8c7131db1734a8cbb0af84900eeb05a6654e97c470f176584fb48e24989328c197696d2701d228ce29037766ed80ef3a377e02ba37c60f467b7c143040f2cc8ee974c9b972561a114ea11bbd9f56f5c3e7548ef2fc323708025172860bfe7398942f0eb1c358aef070779f0191007262424261fc8743846f6686b98ed3bace765ac1}
\pessHexLine{673880673071042e2eaf6aed803e81966202a18dcec882b852c18834570649b752ca600cf0867214601c293bcd09684979388c5232de123e482470bace6851099400049b40286e00f205f68cf891483131347dcf4de6695daf8f97cfbc1df6c956986a130ebc0023336434293d7184ff052c6880b3c231ed0e3187fba692d343cea11b4d3f385275be800c76507b0ddc9a112a2871a9b2c2a9229c087ca881a3}
\pessHexLine{34266174029c9686568327847dd9eec07fa0f6ea401ccefe394a44034ae9e0bac673758c192a45c1aee1c505e2712ede731532ca8a2e553befe241786205684cc0a2636ab80c70a6866c2936d77a4b407841c0932292e0c1e01eb232edd9038130fd9f8e04e82d4a207aeecf03226ca3f3c9fb8dd9e71b2940c708206038f03619a0bca78acf2ac54640018c6770028c098e78cfe57711f1ed5d3bc18dc9d24e}
\pessHexLine{283acbb6e10a1ee82d132e734d3d7178444e21279b39b3694117ab8a24f9dd71e70170267a105cce717363b9aee9cc9c5263f6313c5a74ad02313923b83a8d068429a721b2335c38cec6740c50e018c457b01d93e08b9d9f537491288fe1433d1ec0816c030002e410469d8aadbe7bee6650e85078f54047aea4c9e48a26439859b6730a4f03b2e20213b33f243e11a40d9122250c100da099e114e02d4cb019}
\pessHexLine{743fd0cf8397432b4c4b96ee99c37f5ddb79aa4b800b0485332273e14e087c5d2741f422815cc3a55609669440f7bd118d3985150e3f22cea48e0f73d735fdf5fe38db0428198d055d069ddfc8f615f780c3e93595540217b7dc8e1ca34c0d0000438263966f8030060a38a2e7ed8adee1c247c06204daaa59d08061277ce65e710bc3914096f079c0d75c3b95b038614286ed9906034e2533e1604c11272b2e}
\pessHexLine{d392d046b022e51c879d309d493a5e800231254328c10d8422e88eb011b2ce8a9cc0226297618d485f5374010203777f3a3412c63bc8af779ddc432392e0636c33a90dc029076ee1f168ad0a3f85681d40c6541fdde9f26e936a5bf77e08f15c78e7e8c130b0784fd62580a75336320757a10f38719eac034c4e88e970aeb56b840bce3bb5d15d27ef36f7b73c15b89eb93d505c348fe34431202b407e76c03e}
\pessHexLine{a917e301c540da4caba4091d74ad286e3483bbeb9c40299d7b441e549d251b1da21f376170ab03daaa44280087ab5e20ae214a54e0586ed524ec47ec67ae87f109682f728e939ee9b1b9fed436b7ede6cd5004e3bb9bf5ddc92eed182bf76fc2f9642b1d3e8679604a804a815b306b05fc4cd4d28187426450023a82e7b512aed11d72a7ae6e6286070e119416285f2370b92098de9ab8dd02cff7ac8ee1b9bd}
\pessHexLine{81d330457135034ebe7326440dbb241e143c1ed3fd2f235bd07a26f1c3a8054107be86770390434b35500acbadf5bd723375e7164b101a44a1cc596a208950e184faa592dd39e147481fce116d645576250348b5e63c402a86ab95e0801aa68a8f0421e4e67570f54eb28ebb88b29228970af69d7e68279335f33998c2d902b7d42580110b57158407a8b79c8082d501395af43e5a12b0c847eef0903ef64720}
\pessHexLine{7cffe96ebb69e9e3bf50d5bf7cf3d31f0eb5618ecb6b88c1df3b8082dcd13ff018ec78f8295f8155b9e10ba4a2c19f20a8b68c5fbd963dc3d5c1a5e5abbacee61daa2941141f64a9e87a1b8367eaf4c0efb8965ce1ede12311cb45a8f43918e7301ffc1b8c000c265ed1f3b0af7c2c119ec45822bc700b6c02dce58e3690755d44e49700957aae5822fc9940e0669a08c656604799533a245d9da9248fd8ded7}
\pessHexLine{f6f33a9d041d580d98b265c1107850c4328160600c13e5008d33939154e03ab3a952ab0c2c5cb22d4c1e06b5cf87ddd267ea78c8e4fea882874a6a8795666ed76fcca1121a0c1a5f593a5431950e7e2103ef4020490e42b8c19810a158d6a101edcba0ebb8c66f57b77ffc9237abfa6d020ebaadc7eed4348300ae996681d18f3023e032a514b52a720ba6391bc94dc78eb38d4ccd43a817a423ba8465ea2e27}
\pessHexLine{ec25575605736d41ce03ab79803833c5044cd6111ca3871b6bc280c9b1e647206d0cad47ddad705dcee8bd546898311e53a90aff240513071a0ace29b80e400578477025a8ed126c37c1d74774a42e3021b46a6c7d46e1db9636e5c351320bc812f811dc2cc7a5f62087dc192241954c49c136e9934728071684cf022d102a2218d327709ae1aab687dca75daac0619c02c90609c0df0cac1990c7e06b6cec02}
\pessHexLine{5494953dc0cf02b83b020a862d10738e434a52769c4410425cd5c78d8ae769093933d5096414ff0b21735e96fbab13e024483c9acf90b0f90a10037a0238281bc22f407096baa7de26951d17d409118c19302ea0c302374a98a209294c64e69f80d302060097f2b101a7203e08a6cf49847d66f4c830a9e8355a91b5338f4c4f6180709a1c4e38c17566787626b5b0304701d705aae60c2ba018428065024b09}
\pessHexLine{d56a01780b947388c7d3ea2e8766204b849307da078c707ac83560f9886c2a3c32b8afd406fc14c00c5e93d9ddc90c0b7918bd1e31eeaa5e84d0076d67440b03d3c908a70150493607ec8c2f82bd31011743b03a054acaba0d564412c91cf00be89f4c25d84382e599caf59a0abee38fa3140bf8128036a65581b80351fa827800d2454c687be5360b16ea90c173561fc6017467b9692c37a6f58469650812ab}
\pessHexLine{93dc6dcb1545b8c43658209aa920f069e5611c189f31039aa4085f8608819095a56c60159afb33bd73f14a501a8a829d54cd12e0a1dccf0f2292c8549562cd1bb06380500df25834831c206e56ac6f22528d6008de6428c368bd62058fe5f586f352caf6bb0febd55186810091aa9caced76880c16fe8ab3944682acf2cbf170616b973407007ab8f5005b6f8ddba75c58a8f4f5fa6efb69b33e99c82b308cd6}
\pessHexLine{81e43c8b8e801f01b28426018422a7c719365806411b0073a98cf6606709580f9c0cdc26f859cd8f87211f6d67122cec2299e3acb9c80ab42aba4f685a127258bf8037832f05b0e4467de77da073459f66a57b9a55b9698f3b878fb5029ec0cce075009b6c4c804bd649b075c70929b8b39ef10adcc11b3ae85be78423f3a11014b50a7589d6a313b88ed7a50a629ee13209ba8d255064694cf202684223232a}
\pessHexLine{0f33731e800a9e16a658352b57e5c269c52416e8fd3e6dd3d19e53b8aea86d542c749015502e6222cc3e37a678835c79a6cfe2472edc55df81831433b0613149aa3ca7ef4bb959958b0d71861b0b3d00bb28dced971007e1134c600299c4b737c4f7228ded0504ca2264c3d9c2135aee48cf8794e72b4abf6f7765b3fac4760571bcbdfbb4de1c66512bd02f4208978b0a533ce1f972d73d80f9c0ed61d0b4cc}
\pessHexLine{e4360382a56b89a05b60e86e48aa23739233ba1fd2e84ef64a33071a837470a23a546d80db06336960e2686a301a4d62c3292838a0c0ed1e2047154da410656754ee26642ef6cb04d67982ff03c1abf85e26cf7582c580011c8c620483520cebd2102cbb53f85ecd4dc70afe5fc43ea7954518cfb2e800f4a1d448d10d711b88840b43664e83de5443070400dae22ee9c28a1099d975d6a33b38e597f48cca1d}
\pessHexLine{c31d359bc42c7ae019412f183aebfb21da70433111806d1a88a183e0c07dc17a3b0613e807b76231fd4a9bba48f34513c318e33039d4d8aaac5983980d176f4bb5dc9328b8d0c97c5e15401ae10ec11331d611ee826cb28b455a2f877054aebb140af76c86c61dcd4599cead5e01b8dc9b9a988ea9583ac508582db96c6252a3802523a0cfa8fdcba6eeca7a3f9a6b67052338f76487aa015699c2adc5acef97}
\pessHexLine{b91697319c6ae71477b59e951b7b0bac8c992c5fd1cceb1b40cab997c0c04150f52c8f28ad6d05341bc4b2a4082a6f9d42ff611cd980df6d66d42eb6db1c8b64fabb01f79b517bd99bcd28d0f0612714f7030bd869443b272762313207a069554d2dadd20182b4c3f117c0a292613722cce87ba89d976e46b8ba6581463804803978a0ae48600b4b00c8ca0d91dc948c2f041ae46e303441c740835981d723fa}
\pessHexLine{c22b5fd38dc77fbbda1e8efa3d147b022bd7006340795672151620525ac03f2b9856a25340c7655dc14f9241e4c5e06e18d6f00e4c1abde681d7b0ef5559f1b09d5d67bec5b83bcad90632b2523b906704e85ca354a0b0205a825b78b827bb819ad50e348b8e859300626029a6062e13539d554a6da7b998acd866b84136305708e600cc9287857beb1abc3beb51b03698afb1320b53802d150c04a6176b13af}
\pessHexLine{85b71d4042cb0e87b01c4d4ba0f96c05968e0d941c9007505ef4de4c946158e786b76930df61a9b003a171536f1a4a6181a8a5696dc4eefba231470904dc6ed2594514781250c9a49a8ccdac1806af005b841d4a68e5c4bc618949bca3646d26268de799ef5b7f3efd3e918a4b82c5835a67a2b0c8cc1de58ca567f6205853614926383fb0951e3134598c83458614b367dcb4b6b3a27b2096181f1131c94478}
\pessHexLine{2d34122034c6bd033fc2f7152eafb2944467a547e60a81e03a3a08fccd6535a96b6472919c145ccaba6a0adcb98a4eb85cba60a28eea827ba3104dabe36478418b236c01042b254a3620d87552df112a38593ece8003966e55700a36c39e5d0c8857ce55a1b89601648988d18be79686c662bbe86a7c22dc4d3bca421a57fa90b47bc6fa7c77182a55715108740194ccb0d008b7f183cb28204bb8f70c73b740}
\pessHexLine{410068e033cc816d15ef85e62f934a77f32043edf7c3a44b405b49c1e2b3b2880af6e3ace952c1dcbc11b603ee1a224ac1ac3f651402b5603d3bd0338203bf40e1089d66f145e65403ae1a59c09775f2cc6280fd7780c002f6d515ccc669217a1479d82c0a78a987d2664bbef26cb6270046bb5dd52d89e66a21c26306cb29338fc02bd400ff5c4a9de9869e5bfef0999c75ea81f07252e3c38ccf6526766a43}
\pessHexLine{55bbcaba083af4ca1255f0e76008cec1bf6128b1d856f7612877577b89b2584417927caf7a9f54fb7ad3f614f0387aa0a300e173013d81478f780e9ad7b11e4043f37a8ce00aa85e3cac871854307bd0d80a47913865326d9b6f56ef3f6c4f4aa7e1e99e857162ab4cc383990bf82ed595d3ac83e0085e0bf710c1cd33ffd584a2d0c41a5402f8a44c5bc9ae132f9b15d19fd51792e5ce295d3aa7b4e0239873}
\pessHexLine{6bd0af683c50c2d0d1aedc23e27c5040f140d8d256fe2a26959e9ec175b4fe80986313a232be8035b07a56555a267a32af99950a35b84a17326bc5f5cc54bd63f6b83041c027cdea3c9e566b1dfe3969d839171f58bed26bc5503c983dfe6263f6d972793234cfa5a0006c1b5de754979e71e6e3536b407095d39b3137fa15965062b13d2001f8db14c10ae1da05807befdc922ab9d91db1dbc8d04c9333f171}
\pessHexLine{667a6d20f3d15585be63f312888482e6f65199d8018d9952dd31785c089c55a9d59802688598979352b3bacfbc816035652700401055007612586d67422be2be637ddf229262fd05b85704638012d33a27139ced5df932ab6f5700ffc0095a4f01601c9ecd72a33b70008c149c355417b8936b285a5860f2304401670cafe0147a3722badaab806ed31e17628ef38fb58f40f982d5792aab92e277297c632186}
\pessHexLine{c44a47c0dfdc0e5e73647d2ee013eed564cd170103965759f4302b727fbb85b3b9a43dc0353e75782e4446bc7941ec059d42ac686c3463d17806700fdfde750406e37466a6d218b8ecacaeebfca11e654e002f050c8dccc4d8ce150fc1baa89c6302a463951b38951c2433cc141c781e26d9152b7b62f824d7afab39cb09e970cc5c6dd3ae651bc10d4b0738cdc08db00b8d3700080789240b6205510013911b}
\pessHexLine{685e76ac9662c59ca251a2ec80ce58ed85d5e9231a0c780def0e375e8189610932d938ec3791a03c7002269a0a2c67f4903994e29cd2bfddaefa7a73540c9a85923dd3ed3c3a8f7ea4353457488d6548005d5d72cc946cbdc12be0fbc0abb8d700218de9e413e3f275da9cd5bdac5cc104c8ed009ce07132b5c26cfbea350bf176e1e05b993e6c32e088651dccdc30228156055a56c505ba8643e68ee692bc61}
\pessHexLine{4df8cc72733932a9154046b9c1cead67696d7c138bf13a040ecb627fac0f82ebbb73141628e4e19047c5d6016224f1bb4f708fc1478017221b1debb0d11ce69c8b03c9579dd110d1d183f75b166482609dd0b759d77be2d4b364d460fab01a81019758c042a934d43fed4c9c6adc4cc35ab7da09043f047f5742662967aec06829f484cd3d78e8cbc80b5e8440049fa9393b0f5fc9a30eba97ca803439eee201}
\pessHexLine{e107980416670fb2d2143025cf39e01ed8dae6759ed579479731c196e39ce71978aeafdaca7c188740a7bc66dd42cd7c3d2f316c595e10430a01655714e36a5882236bf5b898e931f2af44fdd179f894d2003d11e91023144f5988ac396a5950a3a5262b1053d0cc2f86a126b685ccd14de844ff7d73bf5d7f4cdb1338135ddc65da20ac660da461988493c0bb63282510445a907ed90ab7d91a8c2838f22080}
\pessHexLine{7260c0655a1f98f0ee4cc55f4f564614010a3c25a240935a829b19c9d48a08d7123d4038e053821fb5063a6d2c9d35db0d0172f47956e3fe08ecc7160559030636c176c04f6f6a6e865b583360d2b079af814016fca7646a0b681b275b590231a58a76f7b3fa4eb9b0c2b35c818d7beedd01b2012955a19726c5704a056bceb3a8b0003b046c2ba0c1b908b0b8ce235b929d51b73e6c7f00e39678ddee33d304}
\pessHexLine{8d468417c908d6ec002b6eaca86585ac09280954b9bacab51196c9539248bccc6ada1d8b74988baa709470913920f069e7017a310410e4e0a20dc80c1c3a8b5a2ba68277d63e62bd48442c915911b3c5697d2756a070b7b1d683a6184405d334d30e2c4bdd6b74257aab00d34ba6a959d035d153659d7656ef06f0be1e6bf7aa86c587a394c8da9d333c64018655b82ca8b9f8cf599a188801b9ddd1036d731d}
\pessHexLine{b6c46c58d81a46af0c7eaf625ad9f7abf7c7c5211d33d930b8383024b083ec25850a1306542179422c0c915cd782346466f2b3de9b65ad2cd6a2a8d3ca2efc346ba90127579e063454f2f39aa5c682110c123de91c1b8b0bf73cd4f96c9967b714c383559a92c64cab7b98a13db3381133a299371ed1d3a3eb74653e6d721e905ea96a93e35c119ecf12409cbd2c848705a4cd1796489d564a0ad84eb7a3c90a}
\pessHexLine{b62552d54365f52602d7c935b3bb582827eacef4671052c63a537b07c485896b6e3f41379799e1f2101d0e1e456889413064d04bdf544a4926567b40f88b409c605c801bcc88615a57e6912b8abb6783ee36b432d3a87f6f24ba479b7311aa7b2903ca4b85684c807302d61338f5c8024e85b3b355a2cbe843e1421b708c71f83500725c51b75b813b4ba3d549e05511be3d2032066864d17b6e3bf33c56a856}
\pessHexLine{953807ee2d331d1b7c69b45c6800f6cd52819df6295d6f5a3d039dac1dcd02716d28afcfea46f8c95ae322168f082a0ca29bcfa426b014099896127a111fcc6a594a4c6b1b8de90a28ccb206249d07eb8c15c46ee030e0136eca8d0121a1240e58c93909d06de051e1129cf990563aae72b73fe881101d9f465212e79258fb9febc181b52986242290591e0722397bc17c4453e0516be38ab11ecad20188b26a}
\pessHexLine{dd427d23f314c3c137a0d24ad9c013ac920443c213d1b6f025607a2ce29d8c61da0a9c03738633ac36c304b58d7ea1e2d71fbeeccefb3bec6d60fd08166c2bb54395a945ca5a01681010812360f19c37843b0087807946b89f8e71c5a2a6a42f0bf59e4ee7b3ec0ee277c37b77c40809e61404281e677aa42b446c80c53ab3d24d6095caa044a6b331cc69b16a89d2138fc3996d461c1601f49d853f308cb89b}
\pessHexLine{0c9102f8051083f84d840443e5167356f3c9186a881f49481516293c0d53cd73af942c849c4c0e2b2ad23858e6a85505c65d9bd3403064861a8449610c256604015a20e2d4252aaf80d2ca13ca2a070e379f2a3c528b2440b9b9c59d1b8e11a1a3e61475062b0559444c81f709f0198647a92c53cdd3118e8acc9800908fe8e048e323eca71ac00ae00b982d8baba461531f234b67455e840fc09ed4ad6e02d0}
\pessHexLine{6099ca3b38dc23a5ac3e1a58fa5671ef4709a06a70749c0b469844a00495e1b69350c10e418d4110016d1a7a95877568bde83b7fb8adefd63f1cc12ad30417b738832ee05b332937417765c6b22104a06fd03c1624f3e83b1b38e5c09dbbc0e8a22dead7913a1d2cd21a12e7dbc1da7804143c70654973964483cf8a8aab7a9d39bb29239471835ee29e117a6ab7a87dcfb2a823286a522c7f0f4cc01cd6a18a}
\pessHexLine{2628328f9930ad32af8d0726702a80c5b70c274e542b2097cc535ff4a13fae37bfa5a375b0c6c7b3f80673f06ce6a14559583584b24a8810001730702a8632e7e5c04d1d5eb0036c0e87382dd2797f7354b92779d06c1b52e6f127005b2c51082fe773049d92e08c9da7b0d49db787038e3c9ba4169e8ec149ea250a8f27dc98b78de6abbe31cf377233210bd524ddb8a59b653a43f1304c861dba3a2e971915}
\pessHexLine{584aaf651116b9f957abcf2767bb0dd386e08d0862521765001158ef196fa17a041ce18991436120f0050be36dce92513a0ff062108e96e87c9d36e963db1e8f9f6192c17b7a20841167046233225712882cac53581142aa65bd12c43ad02f0f249b58565a47b80f5516a97d5cd7387180da7a3c4983f46b1062a6fc809dc0708c43f8f43c73632827ab4aabc077ac1981b68d08a6012e3aa9458e81b8f6d24e}
\pessHexLine{c1d960912ca003320c97aa59ec3a15d6b295c9e1ab5993380be134989642c88149733b4f643d1d3094a59aff82787a5cfc0e404f48627220229b84d55971ee4142bd67c6398690915136a687332f13f45d04fcd5ef126497aa3d82b930c1946c74c3cc374690e1a6563009a998f206dc00a78470c6b34575866ead6c671267ef4cbeaf8b46d59bf69fad9c1d621938e7e0b365850ecf89a4d2591316d4ceda0a}
\pessHexLine{30960bd74240cebc180021608cb79c60caacc7be44eb6e6bd748dfda0ea4ab1054b982aa1408a7016a612108a06b743cb094b3dda2b5816f383d2972cf3c71ab58c43cb558f731c287a7673515d3115a78e2006704384f98982b1d8b062d05b4063c036967015204601eb06a8888d1118b1c144bd51c6dca67651a435aed78f81e8b5dc39d4b562e103c64c6b7308470a932333535f8003c64d7681881bf2c52}
\pessHexLine{b8591dd7bb60e51809f80062896783a833d7c0f188bfc89312988385581a028b636710355b7c18a69c32eb6d4d283c46f635b80e1c329cbbc62a240e1f256a1936d281d0703925d69c8251165802d6c9b35d011ea2e2e14aba4da8d92f969f1c3804c0e9e0f984b11ea1d20e55360173a3e3262ae807be8c2a66c19646a4e10ab7b2f04d05ef53cda40b3a5277b93e06fb6315ef045574f02c5199c008e18061}
\pessHexLine{300dbc1abe8893938e69ccda75d61c425f828ff2b8e06be982477a47ca35a99e988500c46c00299369ad149b2dcf42f0c1404fe5b1328004dc15dd12187ce432b2c6552b629857797c5281a9192ea762a070b62e83dc171e0d254bc325015fe018b45384085034c91c620b334d80c2859f57f6f6d3315321908d786d2e2b1a8000c7396be00dc4910277ee98ce6501b13d422c8f1260ce07377f0dbbaa739e8a}
\pessHexLine{d7fb1da4dfad574727bef25443aedef0f4180b83738687b12256328b0b083375208208e2d553e6fe6da0a36185841b78e0e6f584be5d8da853759adbc652cc40b199063da03a9e88c3b39ae1ef2ae212e2896146b66786c270a88054b183a1b93ca5eeef1fd637ed7496300784240bc02c787e04e7088d473776ce14e2a718b6ccb12e0f28bf92dc3d1705c45463726dbc66810311e13cf2697a8c63c64f60a5}
\pessHexLine{8fc6ad00a45f42151ea551315a1ab79c85aa9401a7c47ff8d69265d91d9ecc5d7934f18cb693cc860247ac79d85be80941280fe7efb002b4eac2780d8b67122d871f304872404670cddc9acca9447d95130cba8e72be8fdab244d604e69168beb362be2c1825910b9156708f235738a2e7c9b6c9b1b69ed897fbd22cc85c859ad238beb70cb80896d79b379187102ac71c82cabdc7781760aaa214ad3e85de40}
\pessHexLine{74f1b91a6c3a7306b6e136a5176b1cd95ec653b049d800244ae5fc5231a019406dc610a87221224beebeec0d9420d6c0cca3e0812d0981eabcea113f0a9c01c2a12cb3aa0b4f02e67aaee8560194f3544e0f8c2558a82e005c821b206ac297016b335a4733aff32cd180673fe04379d65f4db0359ed859390582f0241ac6648ab5c04c2341ad4314ee435d7629ade65e103fa5709753719a964bb860b9f4e01b}
\pessHexLine{286a6e88dee07bacc46c8a0c4eb0bea3cd2c336e327c84e0a9679507154b705d40be397d6fdbc774bb5d95a36e0420e42e3a5630030b28ac2b5179ea1ff765737f0b3802389c87b7318012a0242c25c884701eb47e6d9bd241e3692605c1d18ed514959830cf95452b998627b98594a579303c5840032087abae0ace820b5c3c64b35cd1b6abbbf32306cbc999abc02c505679f84ac0a818ca9572d1960ba85c}
\pessHexLine{eee14a072b3f59ee81118930552ae15954ae89e0a674a1dffaea08ea23825bc943ab1dc2bc33d1010d4766fb97e6593a0b2d5a3bd3285954032810a69a79fa200f8082ffb9628763db00c018ac5386337d70d39df52ba3c1680769644980ccd4586e3b48aca14f389c59eaaf1a03f2915298d7849f076d3cd408701a96053b47d0e65c51292c5e9598735f816b3273dfbaa8867b2301df0c4fd59186d3404ecc}
\pessHexLine{6ae3101901f53e4a268317ce8997c864490031c182f69d95c9251363f01a9cc9965570adb7d90e58d3012de4b5bd9d676acf6d8fa5c1791009a21b97c07269a02b5625ae43571e1ec0da6e68fa612549028d661f62a2f53171e4da4af5a0f455fbb83e4a87e544a6c353302410692589a9e13267822546840a984029f0d34355dde1ec44ae7ba8ec41daa4cd537df898a43572aa20786fe4e40294a1eb580c9d}
\pessHexLine{297eacbdceea22a09cb5c0ac991a1b00b55364950ed799a3d67996c915ad3bab3baf32c34d3d2cadccaa6a8e69e7b5775542e4097159b2846ce6c1479e87f918cb33cee0ca040bb258aee94eeafae1d774737fba0b88bbab992d60a4e4866669b462dd6e1d593e2c0f3531608f7c2b4252963e32403c4129a8c338bb0240ffd0d61fdb76b32a231a814b2cabd921c4bb0ec0821ec34055cc89e436daa6781613}
\pessHexLine{60461143f5e16481435b6bba07cb73f1aeb426cf117f05a5b7c7a73a01b367982eeb9106f82fe6991115018f36a1186c044bf35ad6caf37062084202e107b620baf7d7f6cceea3fbd8aa474148512132919e1bc1f15518ae9e9b4f78ae331a92eb003c0b89685ff0acb8c4d266bd80ca209c881985a7589e7bd1047a2471677580b3e609e82e9303c1e7671e0d8bb1537c925db2cc1870953140a22cd4cd736a}
\pessHexLine{a7941d368e5d7c23cf73680abda124c0d82e3b31f3941a2b01d142407fc2303b279fac45fc4dacd2ca9a3f1ab1505fdb30bb533be2cf1a3d06e2a6aee079b255b82a165d1e8eade3ba6bcc2500b9b0446a0ba5a14b9987641b330cfbb534e207c4c223eab6c705ab0306b88063e22cb7a426ee570246302c4ee4bd5041c110f1a90dd13570ca9887b2c2835bd09c786d6ef127e0a99b8b0a3b9c390aa0568e67}
\pessHexLine{43e2d30aa7f1312e8016e090596c99c31e715c930dd5c4f3a779c40dc2853daaed7ea66a57d9e3716ae26869552bc1f4cb2687d3877910015378104b2d77f370694332fa0a807c2738c7c69a56f02a3aa13dc4a43a66315d16dce1ce7bb04af8e3a00a0f4a73ac32053204e409aa67607f6a9881e7d92043adfecad26ef0e718c2d73ccbc36ebbc9bd0425a26183e7a26e4cac49cff579362333f898cf08a387}
\pessHexLine{b2c4dd5ad2cbc0aa23ccf2f5a231b54c4cab1ec95fb492e72c27274094994c5b9ce0e15282ab24a2c6500bcf83cd3a848ebe2bca154461014e9c182aafeda5dc29dc9fa77db193a073af6218ce4c47a0e5a9abf09da06d094d6b019ae05338acb4e13c35580eebbc011627ee55c6e09d54b9fe789c5088481e63f65a03bcf72459ea0e11c7b0ea27c05b45e4ab02d806835459040c53814c3540141836a0c1b5}
\pessHexLine{658c9d2ad6dc3b9e20e4e67a1e6106d6de9d85178e00d018440d1089a790e798b94fa1c0fd685c6eca76f86fee756678b27a4ad7ae42ccae3cd4892b053507f663392beeb343e3005dda8a9e52c359dd20fa5a5bb06d9033021038191688e2dc730912fe744ae9a0eedbf5e7f32207cc3926bd04e8b59cc4e23e0d01270db7e0795ab80399a970353a300d87b54b0b57e9b85b03e074f23b1ff6f4b5a3baf819}
\pessHexLine{cfeb2c868c80c8a4412e3e83e0251e52c3638f0092b4b00a7e4e711a96e347090058b07d78d4716d3fa335dfa57c3396d7ce731a2a33ea434ad1678cf7ca94fd9886d3e140ee3b779dc2bdf258000079b06f65731b4ab1457f858eb1024edb0cc46868cea3e430c1436932eb25c295f0a425ae804bd62c962015f82a893f98c6530d811f59b129b2e4b6c7e011d73a9067c15ea951c14a3e8d243ab37031ec9c}
\pessHexLine{e5cb52e6668c26b949afefb030da6fa81e296ac95cb3a85cdff4d7c8df2b02d137a91e5519b6b45b784f0d4fd60a177c99a9dbf091ac59273a17a815913ed36de0d104abb7c89a79a622b84e9c5334d48e38c214a1f20c58a06b1876f13cc21d643910b1748006a07cb45fe99595665bf3426b84232f2c2b3be47ac5a93cd40b5f7fbe3c15cb70e133c90868c67a26f0d5c0ea884b2c1f5e22534c0b57bc3885}
\pessHexLine{2d59cc018e9685d398ab0d4ad526153eeca539571a556c205b3ced47f500b8c2294e183fb386c926aa6311cc106ae2094f9e5573a50ca5c63a9c85eb2795ee7396dfae6f7e3d8af6186f01d19765842c542ab846103e26b6925a2a40b8c253af05a7b88d609258e37472e8457be3e595399f9d43db155319416ac1b3a21dd044cbc0be313343040dc78a95aec1a307efb9dfacf01c740b54d87966204f1d6e55}
\pessHexLine{c56b8bb3c73a4796498b1eea17f174134e25251efbec871db54a2a4475f27ac92a6c4abbd479b6715592fb6a2c974b8a9c52fa5076e478e63075c0501e328268805801468911ccfdd93c8f39091db4cba0682cd594b819a2f3505c094797c550ee6f81becbb3b9348f2ba3f796f4c5207a0d500dde0e640cefe3786615ab0dd9a26d06663409c8c771611868d55e9b4c7bd07954f8e3f8c0182e9005da34590b}
\pessHexLine{4c9d0109941d7188bb694a232d830f8d8979780cd55c38893e5ad6839cd37839786802f092c09fb2332d4474258aab2919d3c16f10e09947dc452e9ca4adacf29e41bfb56f89953467bf7104d0001c1a10067464689aa5b7782ea6f6f0ad99870e49df63b3197d8aa6c590e1225e451ff2782b2e43cf693c0df99925e610268097607ff8a71bf427be8fc99b46b1bc21973d1c0fb5679e6165f21fdb9f9ba460}
\pessHexLine{9673dace12ff4c6c702e6819001626cfc3145aacdcad2093ae0291bd0cab40ac43c1dd364d764733ca3c0fc21631a9ee24e3f0ee780b668537e7893a42726505803b739247b1b676e1b66c53b89627583ec5d5ce46e6116fb96480e3c941f3e34d7aff2ebd3fdd510bc3233f4a3c1aaeb95a795e55e56e02126bf029cdcae38d7be90a8cb2f3b81fed1a380f385cd76ed216ff08eaf2f124b7060c1b282df208}
\pessHexLine{571ec4cc6af7a1f34027355472e219f7a9715927c0d71aa779ca5247f755e2e43ce9687ebaadedf3f99e210b1b8b2c37610a77aff8e69d49f0ab9ae5304194b88800282cf1890a104bb36c01106467966e16ae4c2b1c78d4a51972fa2334108aa034b885e7c69d0296c2ca959e27d900a5719349e286779ea0e93b2946ae4cf0f47552e90e2cee4ef1381a360dd054a367029c0e7746f1b08662d0623c69b432}
\pessHexLine{cdad19ef2280890181022c0125e8c079784300ba6b18e058e549a91fa660821f1b2eae702d30b04c9263a14215596192b5dd7b4007b6cc6c69c766066f2a18b99dbb1c16a83b290a8ce715396c76aa4c5dd63c6f4a5b9edb0450639384d3e4210d358912888f259086e34108cc7f0f5acfebbbecc5cab2c7d9c28d188c059e379a3998c4ae600a50003e1fee07ae2d91df57563c14ace6c9ba1a71dafa1f8ac0}
\pessHexLine{5cb85349a6c02a549c192d3ccfdb70063a22e0478b0e4c96ce0dde13a826d90864524c874a99b9f7a64fe9dce1f091ac5f6eb504a3e119b1adf14855c5360bc0751d5622b877b976cfe34563735902d7616c492e34daaa7498d7795e9112319555423951ca6450cea6c01fd4c0ad581857bb95c462aa323ce3a67a093345442cbb9332839ed738c26db4761508c2e0eb1a4fb53188773ccc9d99ce30838c81d5}
\pessHexLine{932e992be9ccc5729115a0612308e03689799d6fb727fb93b56435248c87c6796e407c9eeacb3236685896dff52129c322b65069253857e349e009616b28c632a5efcfac00b12a97878d71d25cc7a1ba0b0bc96940c4cee3b1a154fae27d4047b7aecad008313930d8c47d1cf080c00d7589ced36d0d8d35b778a60f8250911a5da7309498155ae9d45dc2b786c482e42cb7c98900f8b7cc5c4993d2d5d2783b}
\pessHexLine{8d4398fac3719b0e55783961036018e1459830571dbc2d680fe87fe8d14bd6d94d4471a46f967b36393b05f2aac564a87acc843886a9887012cdc8fa538ec55180d3000e4b2843199fcc4d6919f8ca647aba0e964adecd9a02d602f78805fa2ea634045a0ee331452e70b2c074d7c0e12000ac0b004fcbc2e17076442170dc9a25bf1193a10e8eb02d50789a04af3328b087a7e469db0433d171c370f436ab84}
\pessHexLine{6102a8e1e06fb343606a96d9984c5a60360bffdb4c02c6dddaf29bd66fcef2e7102258f612d4c6a2dbf0e64178a045789fc02ca4c6038bc0a09c4c04925c370140a982b59b18df269ddcc3c4cda59bcb82453a42477b65cd53cf60dd2a146ef093c3d9f160978042dcf0d303c039c60f187c198ec30030f74bb49ef666713ccd8a45d86a34b0cdc0750c89bf3ac42560e6a614be2e380637c5a2ec015e9067f3}
\pessHexLine{713b449c66553b8da7656e38ed938d5196f52478e4157c41a7d3ec1ae0171f0ec28ca6b69a05cb446df8c08c61ac708b10aaa6597d238403918e95a7251c086780ba339ec772c39934819102d22f8077b8492ef0f01ccfa81c87fae3081f713276fcafb6598f8d1ec3270fc9cf46a1b1b80d051f95658506e514d00d7064ebb5f2ec513f1402cc5e5582cb26afba1c80c674b3fa3fad3eae821d42072732118c}
\pessHexLine{10ee59c84269354c92f6e114b36e782a47003c15b0c50407cc9c6c0667c38d69f4ee5734ee1cea50b9f96c9e8a274784ca325a2d7a0514ca624f31b384ebff5fdbb96dc9795c47fade8f312f803c1f2e359235e39168d18464fb368f527b4100070424fbc2ef3ef1fd0d12d5557dacc648cbb24d91c8acfc33f78ec8dc3b42e3eab0806e5a35a8c06d34a75050ec5880dac3a8e1e9014fb52c8a28b7b07e9b85}
\pessHexLine{82a182a6604809bec8cdb411f5a641bae7d0282b501c0f38d989b89b1c52797cac5f7449eec4551d8344dba4a92088eeb411c4db02114ff4aa442176ac6e3893cafa8793a9d8c0303413a4e91f1ff3d7ef6e7efcf1f4729a176bfd298577187d155ab78c229d1161ebb4a29b396bcfe2b1d3e301b04989036b24e7a8f9a88f8ff65531ec6bdaf087d4ec64eefa737c691acfe20b39a8d753ea250ea02f13b06a}
\pessHexLine{a8da280a78e275de53529a1e1df00f3f2e61ff79b66394f6f467b71a264fa7624cc54771f140011d154b8aa1b617d08e4d81886471b0e8b093c20de8a343fef0e1c3c9fb2ce5333b527864c6143cc318a889a566dabb8b4841271fb56810b3d16f765a6a7b14ba8bf968fc4787ba545dd39f1e04f3b582662b208b1b2b440a16f68ead9352153756d67119c5bb17cec328d1f05cccc3fe7e62b82327de6309be}
\pessHexLine{905af4d8d434cc8d155aa878d9da864290d10d1d0127e4a3ff127d46512c0d662d72455190e8f113f856ff713216c2999454a5c4bbb0a109aa68eb08eb748297e279d1728b65092bfa43523ce17fabb13b01e1895ff87f3fb78f8b2f78725d5c69a95b545ba5345836056da323be62a19146119dcb38bc7d319e72f877a07695b899a84f8cf7e9c31def98c1db44c8911736d3740074be51800d5d04278de015}
\pessHexLine{5bc952826ee2e5981450ac248a5ae80da90fc4ce43d2a2bd3bfaa4efb6d22b5997685a53dcdf4a478743d84c1aae7aa5bf008374f8f839b756a3e53cdb26503085f4a6fed10772e051e74cb1c2c9431e5a9d4adcc9d38c6f33fda7263b25a0885347516a48fc1bdb44e17aed8c140401365a6b5af027c6b9eb9c9922069c668aff2d1e0a7a15e246d8d76d3c2d95c8f565a2684b10bf194e6855278d24d8d3ac}
\pessHexLine{0fe92dfc32d6ef6f4e437339cae9fdc49b02f369a7df42158bfeaf2122ec84eb89d0a62d251b2af4cd2cbd637785a7fa7a62acb737eb44d681b24cedc6c9cbd95eb81389a47501b53994e8a21676472c683b069a024c020d284088367207f050e5c5f71f3fe89fbc7947a79ee2f3fb4f1f3fbc3b79457051404fd81999886663577651bad572ea7cd11cd391cec551c2088a3504161bcf1aeb68da792050fecb}
\pessHexLine{e7f6fed3e7bfdef1ceb8f30905b0f38e03819ac4d67084903c70a4f728f1356d47fc1dda405d02cd3cdabf0a2f79d69ef8693e34ec9dc116c66a081ca646313c121fdaa95178fa30a0eddcbf25eec0a07fe8b59791072b21a29bdd43cd0c5f07fb5721b20f779992e0660bbdaf9dba129a1328b3d885191160051585617c1a3377600b95e991ba20a028bfa24143cde2f1210f4f3ecabcee149954a7b08c0046}
\pessHexLine{3e3a32e2e13d35ab566f75ecd8176e40a92fed2427b851b114b12252a95b010ef3f890277e1a5faf83778b7920bbdcb90ac6fc995d99c590d6edd305b713c522626595a6680638543ca873730f55949d8e78a1c5a0dd212636b5355a1ab4a6094c14de629059a3b3607187484dc210fd567ad431ac4a7bc66cfdbdab3d3d244ea23fdda12d744828ccc0b78a6005496878e2b87ea3b7b185394c8a89ca19088b}
\pessHexLine{e20ea6f38b92fd30f27ce25bfef8e3c70fff79f3d77b4bf604120e15e4b6e6f1105477d74fe6b96b75214efcc04ca5862e8f63e3441d10a3e31171ed5af3f1537208d89e7f52b46b848ea240d94e6458049674e49a68b178b8572cdcf431379cfc1cd2b1d38dcc6bc0d6d70d8f7fd25f7f78a72074e8747ea43ef8fd1d1bcb22eede9cbe64453520e0a5472b8cb2df1e2d09ae8aaa29ca22b83470db43412506}
\pessHexLine{7c54d2306e3d31f2f10676e69cc93d65aab7ba3f517851b98ff60ea5c84e24d856249b376a51ffc0ded6d822fea278b909c23d24637977c88b8229875f79169710dcad82553bf87c743b8a7b5393a8ff1fab3c8575ed6b0ade057b907ec63077fafae898fff8f1e38793d7da42a1aee2d956f8d9d881a69e0b973599fb77e560fc6fb4b0662a320a6511339c7855a07a3d3ebe6f6feba02fb7ecad7190085f44}
\pessHexLine{b504a7f3d5014e8af063c74311866b3ff1c616c4adbcd10ca95e6845cb321fe2f85f06fd5200fa45aff3afa71ca392bc4ae5de706aa02a929d9ace8a5966685d91055e30bb3d97d77a4e234e6337bd83c239fda16e8f2fe35e3cdb60da5d853f84c846100bf3b12873cfb9851085d5ac66104b1256f5b3656d6c01fe6c2deae4509f8718cd97d1bedc4bdff9969e1e15cc492841415ea69a41f71876eb749de7}
\pessHexLine{90d7f155299a1e3abd7643f3569ab449ccc7b7cdcffaa7bf9ccf933486664771a42c7cf432ca55c77398e2b0489ddbd4ef3a911b6b78184cd83bbbba1003b2e6a1f7d3bbc3f219effe581b74feec42447a8aeca0e4bcb2e78ddce8f753caafc988dae09281a434a5390abbb81c094184c733d9ed5dca7d5b6815115fb4846ae5b246a19d27e0bef4bfc50d1dfeec75af25c638823e4456c80ff447e28a3c7ae9}
\pessHexLine{cf18f65f7efbc713e5de8d9bb7805436fa51c562d6ab3823844789a89dbd1c978c0eed3944be6c6e4429fdfd567f5f7cc6706fff72b34f05a1ac888c5f33ce56c4b4f31006413aac63f4a6544db745e0966c45defdbad12e132157d6763c253d3ee02dddb9af3a266f054fa4edea566051dc19d4310a8b44458944cbf95143ef90685b4a409a8b159499ad1dea86fe39e37e89b65fc7b42eeb040c3ba929a620}
\pessHexLine{ae2b5b53b428882246a520215a5a452713d6bbab3947876ba41c288a833d67ccdb737a52f3d70ed3169ec0c40e5628cb44a894e571108d94ac8c1244c2141acca25bafeb94584d431c3e3ceb679e679346ab2ccd091a557fb21368c5a54f5c7d054571d71325e0bc4a166a71d3ca47170f1d6e874dc2b3c6bc281ca170524b59f3c2c663d26c667900a78a7321ecadcc865aa7a17508286a1d573dc2f8055fae}
\pessHexLine{670d7af759656e876b700cfa6a3443e8bce7e437cf9f4a260a0d8a026350196bb02152c699b8c8ae5c0a6e678f6fdd5b07efcb54c6e18f785f06371184c3ea595c28e06f66d053b2058b45ed5cbc309b10e1a0eb25285797b19ec09ac763cef9a595026dd73f6b1b0e883a263a79d8c3e1f4274409d64bdcac18b4a73716960a48b526eb049cdc781ceea1cad0cecc539482e9dc4bd4f57b6d9d8db257dc891e}
\pessHexLine{346cc55213d75576d18f710a8822263362d4598247d5303f3ae069ac33c80c17c5f37d8029ac84a606abe2d2417f20df4b7f9e76a772f3c145e7a2a390e61845be2720f40f1f3e1d3f0b13b54b3b43813885337d48df2890a1822b0f7d4014be82364bd6a6c2034f077177ee3db81caf114947ab49ae670d7d4fd99a375b3bb30a50a6224e6dbb92a5a39e596008fe497d62d58612d114db1451a915a740a535}
\pessHexLine{018af678c23ee2fa397417b1d531108a55ac4ddaae48ebe15d38b81a5784e78d6a8685c187b2640d7c102899e2123e9c8f7fccdbf3783e640da8ae780adf356d6b0a05a301c76ce5449105138e1e49d77190036d092175fdd7e82de1c3f3f8903c1f7f77f7e541e166379d4bcf6bad8ba6a1d49845b2382ecea7a87ca245507c8a5a6147496ea39e24668a20e3e3f1ee4ba9cc59cd63d6d6bf355ee732d3a6b4}
\pessHexLine{3d8db57d078502ec1be9a78f4a6643793c289e2355c56911d2ab0ff2123a957f3649b9b711144f6ec5ccc2235d25b25b1178636807f547d3ddd687332d0941a08ed97aedb653458003eaf00f8ffa6f37efe787bf9f543a52e750b80989534962cdac8caf550d15d57925895815bd914b1a47750017954d7f23df373eb46b6e65496e1b542ec5a679ba71a669eb604b32173e140b1d414c6062e73559a8ca0bbe}
\pessHexLine{eaef13e25af40d6bf57d401862d487c63c64b78eae8a77eb6bed71a5f4c85971469db0b81afdeb70e8a50f9889a019bf87ca0fc55759045ec37ade3af9000ff59cfed0fe7e5c175c7c38818e814d29f297ca1e023f3d0d1ea9669eda471ec3704f297746b7083b747d419d918c4abcdf0f8ef6ebbf287a8f4febe3c58863a5c29b2ac21cc9f6849b0e05868a70c273891ed7d016e571368bc0ae66a9060e4a93}
\pessHexLine{42d8713d3ce2d7a79c3b775bc938fa8005c2b78e5d1cdce2468482b57704e284cbb906c18d58688e1aeca4958d2ea213a91fffac012f7ea4d56f59348a955203ada0a52177275017b8e259e811e6ceadcc34a2215476586da66db3f2734a0f8ef9cbebe6f98849df079f201120e490153d9206a9bcacc476b0211d0e8b4c5547fb53fb1645552ae58c4ee343ef801af116369e0f97c1805b3071ea505bed4ad1}
\pessHexLine{0d1714dc44fb1db793152fe6ea287cae935ba75d6946559aa2e53c3e31dce53b52e022bb2a3be69e045ca708bba86b6874ef42a6db1e546e6fa11da700d04d3c2c3728afccd4b23c38e0170477f2fa47a8480ec1d0dd0ddd1389e2e9dab1d27246e075d63e3c37b295572b6b90e8699eb2fcd89e1ce8ecfd16911f9313004c1809157db78ae5097536ad1a227ba121f9def453b7b68fe2834bb8cea3976bd653}
\pessHexLine{c39d6136c55b654091d55ae87a568ed360e5a8ffc9cefb9d2ba2e1519932f4e4b33688f55bb86a704912c693bfeebef7d44e8b8820f0e6ea814771c1e2b6f89ac894186134fd58f14a8595949425951231e40cdcedb5fe9081f1d731cff7a6fe54a5788599b1a271a8e79529005a28e7a61953dc173d1b5c1634e6a6baa253d48a86b816d63c38dec529e79aaac122b48a0ac15c34ae3113725882345331c726}
\pessHexLine{5423238a52dd88380ac324a373c79dfac38b498afdfd87bfdfb55ed3e1eafae35c2efa288a9166c78effb8bea5d19feeb1b17148615621168172cdc07b1a64a8ef12017874b4331f6f2b0cc60b6641480fe931ad1f0f023b95a59d0ee4377b563cc012dab0b66190b17133dda63c5489f68bcefbfbbfad771f7e3cf55908f1d0966bd551956a101caf6e37c1e94028f5ab782416c4daa6f250ab5939968a03bb}
\pessHexLine{d778a803f407b6fe7d0521232f43a19240029a2d879067a2a32e45bfe98db4680796c4fa514d1db59e3aa2556713a3fa0786bb25bb3c6dbe3fedcdc0dd0b9f988079aff8a5b0a7b859ee612bb1e9381bc548dce3b1b36842a30adbd86e0a20097587875e506f8bb3ce0a887233d864da7150490dc9bd177b9456595c0094614214a7d0e6cfde86d12339ca0b4de163d11f1bea9e822c4a1485e984c85038d1ba}
\pessHexLine{e96b214c3a8d52f561a42b541b96a3de55ac48d13414c335eb4a5c473e36da0feb866af053e6a77f64c5d0e2469c1e39ca8a02df14451fd1d52936a2255c2b6fbaed16aa0439070d2fbcf850fbfaed5877f34c1552145b9f5de4914fb7b5620c2940921c3eac15f7576d5494502b2d3e941555c1282e1a1f02985fbb9ebf6f371f4fc51c098d421cd84f9250aca7d6ccf635bcf28fa37f450718c9dc2c0e14b0}
\pessHexLine{58d1491084e7a90f09c007c6bbf9f3fb35ffe7cda7af2eba77bce20a49df36a4f450fcf70477da1034c2acd449f6aee4260c6a1749366f8a9951ed1cca0e21d8c746fdddba972234ae73f4e75afc0d82e212812229bf96ac189d17258273ce6011eaac86b237e580a278866bf3839bf318f2ce6f9b8af30255e56800c63269db54070f403a85f40ea28f5c130abadb2b64563473845884df8dabebc981ce7f18}
\pessHexLine{286e711192b9f32c421b620a0d75d1893878c540921e30ca25f4434b56924b58c02fceb87fe0eeeead18c8dd57619a2bc444c636d5e26b2af0da51f557f4c25d54a9a08a330b90b8455766a4bacb2c4f5999b2ba7f789853638a534f033b10d1ecc72b7f41de945e58c40bf31a821f42e411795abc2a0436b745704100fa780e7a80f48824f3b2ffe9bf6e1b20ce7dfe30254cb8242871c76d0e8720b12df11f}
\pessHexLine{910501672d2af6a28966a7ede825f543f8563b39dafcd0cdeb2f63fee6e6a71fdba713b9a4a87f0cfb6f1895195c9c639e1c0d9ef53666ed4ebaf75002a6105bb0a91845eabaa86cd737ee4f8c77aef013c5d9e0fad527c2bb5798d906fd66253b11af85e5605f5bb900cfdc8282376fe3de694515bed713c35d78b562b524f8d1b5bd05acc8a373204c369252cbde3af528c668067519546479e31373151e6a}
\pessHexLine{870de613e37dbfd61d95490c110b4e11ca622e548c210b3770c656aee29aa082a5d8f1f0bd9b5b810c6702b4a5bd12c343b29a5f873bd3303239ea34218028d2a16f2204e28f11b844a5c48bba963887ce4cd40fe342d70a7e6e1e9b53d94f6dd05f94eb4fb0f330584b8dc2c962c7a5128248ea76daaf93bfe662135acac6206499718bd5d13c0a24f40d1ea058472ff71157eeb475a15d258613b55a82e268}
\pessHexLine{18453a9283cfc4fec36273b6c2f52dfda33bf2d82a3014e977150a5bcf19ecb26e4e7b22cc92b00eab78cfe2db4595863e27c6d1a4f94cf7acd2509f42cb547a2d7cac3737f70f41e7afa39e9b7f0b7b0ce1482cc793a24cf042572b955928ccb5abac7ed8d83b60f628878ebbcea43eb3f6ce8327e297e1be5c949df475357a35e9ec47f14070d568e7d7928f12ef992aed65620b567b150fd58184b3452314}
\pessHexLine{4dee872415ce87e342e7f349d743c08ebd233e21ba98706fd8b9a1a6d4a8206a35a26889aa6ff149ff332c622846c7037d3ab197e78d7aaf8aa75239e2fb96975d4189ad30dab8384f58a6607d4eae3558a76a8ede7013aaefaa13ba6c7b6a71cfa4e7c4046274ddadd878e3b5d49ea0e222866957170fca02134e1b581c85e82d94aad32fb2b8124aad0f049b3fbdffc81de0bdaa5b48515bfcc9bad0188de2}
\pessHexLine{7610a53b3c560c85277c71120449b5abb6629080002da60911f459ca5323fef6e6fdcd4f7f39552bc603be076eaf441582922a51c58ab5faa4436f953af44777e547ec4315cb7586b1d1e81a4cd0b83d35e0f9e9706d6b2728596c5fb5b4533f74faa3123e600732940a15763cd739905d9a949b9fcbf62a74e31fba93bfeb3779c6fb04673b0065d040ce6da6d30fddb47720b7d021eada999ad31075997151}
\pessHexLine{67ba6d6c5a56e25579ce90975749f950b29bbc6c6edc5b32cfacfa0fde5715cdf9fd3a8c89142558c00bccd27f8bac5c14577bce98e791405cb9d2f7dcbb8e3622828ae5c77d8735895362793853880f111b55ede826accf6b84d13637f359bff3eddb5f9dc400e508105f5a45193707dec3e6e45db0d34e6a13f0a3f0eaab5f35631316af68174271e63d48e3e772ac777f3e7c203fbc4783ebcdad40c0ef95}
\pessHexLine{6ede5d94a2690755d18ce4455210b44dae7577ec2c853734dba8b743412d66612153e8165821b2dd0bef79cf9cc231ee9a9aca277abf34a7f6d3e9ed9a10c86eab6a8b5275da676ac2e5e861bbe087c39e2725adb1e2b050ba78d11c8227227f4d9f66ddd301fedc593cb232107f4b61609a01d57aa4ed44d4c52a8b57c6d787a2688e4a1ca314178db07b482d7bacf7a28d57afcc97dad677fcb50f1f3f7ef8}
\pessHexLine{fb69ace95c4b7954e0b631e2efa683e05a0e5307d3698fb6a220b7c40a74322c1044db25ace814e94c4bdf604e5f34354eee9fb01b290224a2c862a894470945eed5ac4be0308cadaaf89cf66e5f8a469867e828290904f183fc0da67474319d34a387a164d58c4f68ff79c1044f84c8341b3480021995a35c9d66360f3dfdd1b27294d9f59e9792674ee837371f3ffdd79bf3ca642bd2b3638983fb7dad8617}
\pessHexLine{eed5476ab814147a52451ab4addbccb894b75e1a260a440501e7155f399b4b83dd18154c7d443acd20eb2094bca652beb86e54d8343cc30751571d744d6f0a03600a288a4085f5b8e7dee999f3c11ae3fb776ddc2d56123a170b290e4f0eef42578cd18916f0d19ec19c9e226adce363d9e278010e4121dcc21a5467df7d93d9bc39fedac92bbf48a50d8636069731d3c3a148f1e6680f35d46634fa28eda4e8}
\pessHexLine{a51b5cba6933ecf842ba7ef5b9e73fdffeb84e82a242b176c4d1d577986cbaa388bd3a0cf094d7318d3aba0f774fda66488ae1a19a2c2ee5e11ec387674ee45f3ef79b4fd4f69fb93522d0140523748845411d0a04c3568ca4526ac628670a59f6cd15cec2dcad8b0d44acb7c540cc3d9541cf9cce0f8b0ebebb251f057920bac929d399c0c5d0b0c5d5bf45fb87d1817693923f71496b146e56476ddcccead9}
\pessHexLine{50f1fab95cc069b10fad3f06c2a3598cb0dd3216026d04bf62a4b52db971a4f8a1f49512d2afe85ff0525daffe486fffde4ee4740b378d3b1f5aea9367a38e5e98c0fb34a83f6ea4c751fccbd5a475e869a240325cb18e22c16b27f16f371fd7e5a1b65647c8ee89595de6adac0acd0f4a1ed7d2eaec3229138e4288862eddb294d8ad3fac100287eaead90867bd392401f5b7fffb492566cc4d5b7624fdcb1d}
\pessHexLine{d2d616386cb031d071a61b468ca74e5e220bf9c9442c21440afc326695f6da09fd92a74ebf59b8ed44c1ebd38cdd04605dc3024f91cee9532a9d72f9644c6bc625241497f631570c4269b65e9fcacf2775ba50c20cf48a07ad0aad8d157772a5456e4f6cde03b3958d392b458e4a1c9e9410d60eb9299fdf57e3f8a2391dd239778b3df5fb85eb75b45b47a2e230bee0fd338ad36c6a82a99511240c486709c8}
\pessHexLine{da9ca9a38965aedab5b0af9ad02f09fd3f3ebfbfdbac3c9bed51a8214da49d2dc2ffe8cd258f8f9411b15572157941abb8cc2c86ef151fc7127e551018b67fdb69bdf9757b3fd6bb776762c25d7c76a5b674fe83d9873fda043b862c4653d180ce713a07c01792d7e16b3a97b68ac1f19430bef11c2f5e63d1f22742a17fcde5e06a488f463ac52632621e04ab83881c43d920a339bdd69b781e8dff06d3a313}
\pessHexLine{fd8febce5d3a32024bc7d06ce74b8fbd1f6a374a33a97b4530fac0914516d9cd8d9ece455323361a3cafbe6ec9fef07e3dbce1b8b19f8add9357f27c087f5a1a586904d4e275b1a32c74d2443be812e4c04ceca1862f1617d76f33b3dfb7fffaf0f904f99792101b72ce0b0751b0830c225d287959bc39a995f0c2bfd4b0f1ce988537378f3c09dbae6f34a9ef3ebffb74738eba2997752db5c3b85d8cbe2761}
\pessHexLine{2745d06a13d61d829182b74275bcf82a07243ac895a7b4efd06c4df1db4ced1ebb899c74d8941615c8d7549cdd08e51992f3d1e7cff5ff620d79fb0a431f5c8b2ac66227d55df7d43c5c35afb79ffbeda73c6922b20a16cb97819ab2a06e73119bedae2d650b1e101bdf29a13d432b5e406527615d2fa23b7dc8afdbfaa72968d4c24b4a72266d74c2311bdb5bb9d8e8f8d19ce7f01145f1a24c43ff7b114c46}
\pessHexLine{f596def4e6ddab26721111fac0877613d9d1a4c4edb766012851904631b1d644d0d7e5b582fe0e4c8085bb02c212d16f65e917cee6bc32b50b4ef3722da064a90218827229214d23fe5ac5f9699f615f178c6a85fc352f67b9930835dd672c75fff0acc0779ac0bb37975ad533f7a01fe94dd76020568d967b55dca6e0ba3b1c22bbf2ae337e6adfe0cc34761874b70a813f1b5ade338537bf9afff1e1e60457}
\pessHexLine{1a8c9fbc4d8dbd41214dcb8cb1335ee6da241515af24ca583ae3eb9b0846799a81cd515dfafaa9dc73a2bd5936fab2ac7647d85367561cd654fa3fa20e0e82666851a4ad9cb579e956da73c7f54d4c7440be6252dfaf8f7ffdfce96ed617d7427bcae5ee9d4767183d96aeafe67276557c6c84808527a251a9798a4eb2d244a65d4ee0c0bc783ae7af99489af73514687b10a048b5569e6ac67179a0d8bf22bd}
\pessHexLine{833e72bdabe3abd0571062d5b111ec55cc7bc1047e7a73affeb751d8e8d1e32ca52f8fd2a73321d359d5339d494959543fdb512f850e6bd946c12dd26a268c36eb4b67f005481f4f67f7cf28f95682f5a0e44450a55263ed6a5041425a4e214f7071ea6037643d5183a7fa0d5506acccda2b67f473a9c7c993251df71387a1e16c8c7b879205b43225d88748e3d199a7ed8283715bf370685512172e8aa9e7f9}
\pessHexLine{aa091d52279f4e42be60b111c8537a43ab4260f0a813d22111acd019e139a3988c43ecb4a857591c5471fb9c03479dd77db00bd7ea1a33b6ac09f9132a3f8c0b06141506c63175ebf00cee7956f52308134e1c7394c0518ed83bb9d7cde6824c8b90f59c05b29abec4f61da79d26e0398d879db65d335dcdce2188e1d9d4389488552a2e26d1b5574de7b809fa61fdf9e6a74f27477c1f5a140aaebc7c6bb99c}
\pessHexLine{425aebd62dadcbd2c73974f082a1be56396ae443a82ee166255e99d67ad5942ebd9fc470a8c008474fb0e298f647488e84e4b71276f5e81b0a166ff18c881f077af9d44c5a0a1bee79be7d6c3a179bd76f0db634a2966252b7ee9a89881cc5d50527155bb022c7a0748f39eb9aa3056d76631b3775e96567fb58828b2914172818acbbe4e0a93c48a9b5c0b88d87496f63c2c82d50b76591e8cbe28205a518ca}
\pessHexLine{a6ebcbb6c8db1b0a958f8d21d8f2e9aee48de2279af27b52358ba54c472b4d79513f76e5544324192cc564830cd56c86ebcd6479d17ae9d1b97399228488636821ccba155d477a1ef38eb978c75b2853340c178418960f3b0a4cd932b5558c1323df2f1ef9deb02a063d9d323ddaa5413b81e85e3390df0d747c83405baab82b563aa67aa1180be57aec26c3aa2f9fc5f1727522c0592d65ee412cbed1506144}
\pessHexLine{f97d400e37f4def1cb1367f34a4311f9a8cda5c950dca2915df1c4be7cfc8bbdb893be436fab4f010f074205bd8e6504d43b65388a4a33667d146776990b296e838d67d31486092f9fc245005fb86f6899a916d146c79187fbbe7054b60a9545e19f1a1039de1d3bdf1ae7c420aa550ce9f6157be18130d9e80d9c42408280534101093f84b5b6d8f2c29bad7584446be81101e5e90f9338ad89f761c6e72ec5}
\pessHexLine{efd61d97257183262c659597a87bed3db5b54965fa9f48717328363633349340b5ac582858248836d4fadc5b95075e0868014cd388a1b954fcb48b02249cb22cf20883b72fc4920477f64838bd2b204414f8266a2ba15f35fa054db0c62b23d86a78df4bf460ee825b5fc14647e1aea0a8db28b754ae8dde09141785e630b416f9be06f167cd82f7ec139e8f5002c47e7557702337dc8fe25b4d4b7757b4d6e7}
\pessHexLine{1082c1e9ca389ab91490034f02fa78cb8eebe670711aa92714d217eeb5c2df851d8f2d4e3ba41666a4ea0823671a8d62b30e6139e017fd89e894c4eba6710962c614262885e047661edafa0149476aa3cb8c4670422b5f23da37de213529ae29c249f14748bb5c378f4ba8b0e3f0624491677137b83f5e8a03f930208a2221d9ec3e783717a9179669d49ab92442af14bfee73b878d63cee9421af2dfa2344ab}
\pessHexLine{1f9ef0345c6878607caa6d51b54368171672a8877de6d6b09d5baca1e8b945e8c61304ede3b1117526c6f8f0f93d663e6ffef16f779a6e5a42e8635967302953a4de8229a3e87f5791b1a60965e898be0e3da81b5c8ececbf6aef288f4e2e17f7773620dd362a4de0d8df95a86130512029b29f98c817a42cf30dbda22265c05f5bade51e85fcc4a1125bf78f49ff9faf71f4e2e07311310a0c64a485820fb44}
\pessHexLine{c3ef1ab18dc91a8bcd2b6865270e80b5c9a0d5d861878bd9c37e324cdd338bb77f3975414730a35ad4a387d6dd5524e5a2e0018055b1287b8ca7d7708a8da16a824ad96b04640a2166db3e6ff85f5ce3de1c3cfda4a37b60258f705f4ca8f1a2afd0f42f0128a1d7253826645f3aaf28165bbedebc8eafd75a0859b5178ffe878f6d9c96e78aa074db04c7951d843fb5def44945faf77ac6465cd46a1ec5e9bc}
\pessHexLine{2127ea761d2e17db607611ae1bfe28d36f775c98e65052c0e750db0d50ae13279e20285230a2ee1a1b43655c2728afb175285c2331ecbb128b42fb4b27f2afeddde713c70bde67c3d8d8098bb618acb8b97d7519ad4d337b3108174f51265395b55805fa0d059eb6505e79e6e8b7dce9322f280d0a29472bb0c14dab7273f45e2065d065a4ef9d81c9ae769770956d49087a61c5a705a8fec912999f87ffcdfa}
\pessHexLine{f1d35f6ee3cfaf390a5f396d17bd47444e99a615edc38a709e2243e40d5d211747c3a229e09ba8bfcbea7028715420e5565478d1f0fff9e349177ca2957e1b2b3cde2893125a5e3629120584b8855a1b6541e5b6e75630b24ffdcb0b42713b11ddf30606199ed5b7edd6ab027cb6fa659e96d19a78204fc5080b08f05124ce31cf79561d8b655c28c26c51d1c977d7f30b06be7bdc856c83fea81a78f9a72443}
\pessHexLine{816e53fe9eb2d111cf8a7c3529b62607815dfa04d6572c4711638f4f11a33b03ffbccbfef9d4a84343a37f5a84beb7c10274e35e45cba7f01736dba938a784e3dae23e7447cc9b794c764a80be87178c7f093ba85d52f244e0119b54051741aea4a8b3b81dc50e0f535ed24be84871bae9230f5923e10d3fe23583f318fbe1fd1d42a2d52ec8a10952589fbc60c7b4a362a3ac442366ec79a075232275236c82}
\pessHexLine{1f4b1646e86121229ecb75d378e06a3466446191f4a194b41b719e7cd4bc6b3221eb601e8a215c735178ceb3b5235199aeb56a57cde43737edcf281a7c9d859859d5bedc4e782ba74a95b41b5e9b9d74ec743cb5310d324a9526c43e051c0189e9b647cc5d358bfb2ecb975b021eca2d0d7762a5b721286e16ded7ca7c782e2821383a51626e1860d3dc303d3eb6bcddbde454fee9fdcda7d33e2ab3024a5910}
\pessHexLine{5f451b2b50be100b1d8a508e62261bf0375b4199378b1f551b5a4375806bec119a7ff9d0173ca95165cc6dd468bce3a1a23dc2a4435fffc5102f9db84b6042c09df4104773f483f3eec5d357bb620af77e04a3f88b5a064695221f3a24d4b03a8c1e84024528b55d1cb2971bcfcbee06be09da333abb4551f58a699cb7917adcf5325e999bc68886c532a25b0a5d62b2a2f19aa0a7a4d60b391d6a11da0e6234}
\pessHexLine{357b3a5e9e998f6e9f5cdf9cd79c2b9b5b2e717b8cb4f0231c6e9732044af81c8ee523a29f1d7fc432346019593bb173b545f4be66f037fff8d7bee69d6a676af5c80fbd8a8daf9ca3f81a05d9c868521f92045ad1acdfd94392c1c2794faef74a4edbf8d74de36273c62a9cd8dc3c3c085b1020ed8a062ba58c72b6132dcc68491a1e3ae9a814853c0c4faa4e51f64f55473d399d5fdf23c1c48b4844647754}
\pessHexLine{9b09904209026b22d2766611442b0ed962b12519fefa62b32085df1444f809af9cd24518ad46343186418b631d3d277d9d750c389b2f1438477b480619c56fd736163b65d2822a8e197b7ce57c2e6fc2e3488ad474f8b84dfda5e706bc6be72ad44d9d97a1b90a59c03c7d16f68c1bdd2ae1bdd0f4675e379f1fd63bae404f77327a5816fd6ef12a6d1c456f21adb670ade06d4047ca3411cbec1187a5e1510c}
\pessHexLine{44c41a25e195ea53a50c0fcce3ed3a37b44024381474b467c042c763212520192682c9cab038afe6b102e632e299a6626dd1421542f42dbe7407f793b2819cab327ae669ca4c2f489de8686e7811e470a86cef39799b9e53f09ede8f22044e050afec8f165f1ec1e6ad5c857ce6d78b3cb53e7656783f66be706a3eac860f8d247b8ed5a6e281008032d6c19ac7b6662f9ae7dfcf3cde97928dc6934212c2cda}
\pessHexLine{ac4686d353b7612ca6a29e6bf0adf4667dab11276fdbb4f510bf8c8a77cfcd6767f03ae80be22056f09f419f51c74323289528bdf2d012d088d93a1159c115573805882e3c21de9dfb33a3e617127b77e812ba713a4c8a92fa237db4c673a584ef6cdf47530fc68d8a07a38d1994615c2a1355bc55dad3d5e167435f626b93cc9ac8b12dcc89e1172e6807fb5c441645b2267e1cad6d3aa9adf3027a4d41dc34}
\pessHexLine{96a00b7f3e6ff88b4bf5a4e85e94ab0f9d0ab437bd412f5a3f5860469ba87b1db438963e8969bba41ec4af6ca948fa53c0fabc610fd1b6330a1729ba1119d6a9152cb7b19576a80b8a580931461b7a0c49d8610d1d6edad169685edacec7adb3092f19f9ab6dcdc9ddba811f08b0d277d5136e08c96035ea42dc854a73cbd3f0a07193b7577b5869458a5394c9db4b86fffef434dba455d5425b45cb8ed90a8e}
\pessHexLine{86bea061d9f583b74f932e096d2aa4c95040c4df3c0faa3f84689e194cfeb8deff749a4bf4e72a087625d52ae6c81346c5572d6b0b27de16a2d8b288b2a08736043e7675a278a38c483d7579c9a067df194b33a5ce9863c50dc5d156e077b2ae733b611a5d967cf312354ed766572811cb6d34a9287ca5170dfdebf5f1d3cdbe39fdcedc8742cbf467d75883c0a1be6fa4d959ec3469a37b1e8ee3cc3b7702a7}
\pessHexLine{08ae1579d7474750e265bffcbbf54960e1c400323bf42fbc6d29acdee975163b448d0f415fd1926607d2d0cb251db6dd2b5fa63625d58548e97377d9171c7e5eed9650881700c7e759d17a350cef92adc87a6330a773d7486125ec86dd4e176731a8e3f68108d8ba66f00be029362e7c54283351f68cbeeda8a115479733143cd6205a22ce4837b61891629b0e08fa6d0afd63affa9a49dc5e597d5d8f2d14a3}
\pessHexLine{d52fbc21892b0af5632d18b441d76175bc61cc03f189826dbc527b6c3847fadd461dfd5553b9c73ca7e043dab5ef832dcd7bb7b1256818bd567f6bbec2dd09c50dc6d4962cafcf33d6dc91485cd77d9edb06cdd3b75dd371c6f3554ca5e47a9855d2b61f4501109737b4c2e0edb957cccaf79ed66e0a13bc353bbe620e6fbebb99f3e4263bb9d1c44aa82fcb084e2e9e8aa618bcb243a6934fb110f982510baf}
\pessHexLine{2dcd4eb4ea208ee250e3b921eab1a908027dfa78624f5f7642981143199caf29b95e4620cf159c4db131b6bcbb2a92286b79830c13bd2e28485771ebfa9a197dff71ed93a9c0e2a982f07e0723fe782bf0eee9f4a366dd8811683a5bc72bbb52146cf025d019c3b36f86925f3f95f3c5c93a4b4b39631c2fb305ede58d3f80c83d9ab66d287a266160259148359e371899e97ceb138b21f4d7cce8ede77dba38}
\pessHexLine{7b1be52a8b408d828a8e89ab63f7edd768518c6197cd512a0a7dc51ff29a3588402a1d963d85a0cceba772be38843c23ae9004625c9b5900b92f6d7081358fe2548a82152e8c1da69824771e4b0988a753d1a9faba637598737f451bca7235a3b5685004137cd301afcda3298ffa6d39ea4614871a4e48a8add89082bbed0b4a395c35937bef4af5a76bab88c87663a91932dcc70a8f587358318af4a7827397}
\pessHexLine{75223b3ea28a227e1386d083f6ccb8ee34fd5ef8f2c46483cb4f245f17750c057d36dcdeb36d02622d683dd89f14f9ea1c61e811a06f0acf8243dbdbab6670514e13798bed45b00e323d8408f08633612f1d1adc6731b86f1311b4bc44873c5d7d95da3b5bc768d7adc325df4070f9b0aeaa48b4e2079638ca3e89012986645785cd329689b5053f45ef958c84c54145d866bc6e1a97b72f3c185accf084477d}
\pessHexLine{a7b60ff45f2392689ea646146b7d57aca3c8443b588ba23d1b78bfeb2bf457cee7bcf48eae7f8574f19e2da2ad5d9344be6f052fb35132e0ba301d34db0bbb6fec583b6244b509b48cfcdae5f9ae8d8f1f4e0a010b56ac02c7dab636a2594067b99b08db46a319cc368a500b55570b03f07a3cb04e21ab369fec3d7b6036f7f509f79d9289c759c1ca3316a10174c4c420e704cf20a417b9612c1991453715e4}
\pessHexLine{0a0a0f683898f6da89bc391352290a13ebe8a7281b2921d199a899eda9d8dbf1b04887eef5766662e16157459560c6cc9285e15e3d9f7b5af0796bd92eb7deea2c82b24ac02314964400136de55c902252c06b5d24232a1aa6e915ed84fff4f75e39a57df3feec4281c42308056fec8a30796cf12b6d6bb1496744f8799e7168d8d054dedda1eac8fd8df64d11c479e53cee03bc5307250b6a8aea7ae5471bb0}
\pessHexLine{9e161f4ce1780129c15541619e258e6c9e431523c2666b52f476dd11bf95843cb51bd632a3c6a833a20c80f049a2a2ae59bcdb27d6689aa72d3368c5560a42a27d6dbca522fed6e599b09b4eee5fcdf9f1d4586a66411f31a109f7cd7d6113ab6ca0b4ac00ab48d3c25c3a4c405d33f557c5075d6a027e4279b99b47bb04fee9fda900ff5a8bb787455731d23e945fa0f080bc41f578b89b9d8c45e4bd89e30b}
\pessHexLine{50e255d1b9efe022e2b1817e29c3fae9cd77bffa93e8cd3c6ef5dffcaf9bf97efd9740c86fdfddfc78e2d041f2465d218686d49862e92a46985094272260d714f08b76aaf7abd69c97a50e9ea651cfbdd42b667278bf7cbcf9e9b46f04457e83cc2cb16277ee02043a6ccf29c63d423bdcbc91a2c1d1a745a10153fdde9dbb2131f66f329b375fa58b4e98a9707c3de469a33723e3e9b9028292230a7f503485}
\pessHexLine{794331dc8361316515e66c33de456d5f67bfcdc4eeca766802e9d0ee5c58d975bf85042c16c0a837e17420dcd0b5b9b467b34ed2dc3a4a184c07a29e4ecab799d36514990d354ae560b49f93993d95897a267755c255796024867071568edcfabf1bfe66e2acd67a67967be5bcdedd8db2bea05ce2d0cb1d4a731161714598bdf3a6fe88eba6224216cdc68706a184811987b6a022cc6cafd9e067ddc3d4fbcd}
\pessHexLine{34aa02d59a052127c557510d8bf23655d3e0cdaa586b294218a89a8bbe51d01d3d6f1baf98c9771fe6e777ede31ff6fe699d1a4b39db8df0a2f53af5980e78f4e84075897734be50110352208ebd4d25687ac185361b5e98fe354bf3fdcddf3e7cba1388ac31d4a252415f9da5b1d1cc2186aa44d4c7289a6b406e846e93a338ce0cc543c1bf2610eeee53da7efe64ee937fdc937295a675d822678afea31a0a}
\pessHexLine{b89497346ef1bc14fb3c785d214423ce16151a5ca28dd9bc623277a59db6d52444bc4c1280344b5f2753c68bc02c211109df41d7495d8dcbd2a63d1b7176547c46752abc7622e7e922161a727b3a0cac475482dabe344cce705519a529f2a44c8b81d2566f7b8b9f6c6d651404f2aaf3d5f3390b81c18756e9caca9686540a7c23d751bc8d389c83e3eaa5682592024ea15f553862d9ac1dddfa7cf5777a7376}
\pessHexLine{a2ba02df514fa6efb18cc1e3616445db01de457665f17eb2dbc61158a1a709ffa6d65ce8c82acdabd2c4fffee1ed2fb269fff47e9c99e389b22e9f02771ba2ccf45f04e43773f3b6606ce62391cf45cd75376118e13b7d2e85e23c1b776957cfe8e3cdfcf3ba105088da3e5ef8a25a410dbc4e07b64d10e82eac09a0b4588509ef889cac1a85c61b82805571a83f5e18f68cd95c48710bd43b6f53715d5f0a47}
\pessHexLine{01517d2334d782f8e351971e043b44e38430569e8ee27dd1a8be150c5a8aaf9cce65dc399eba84711577fbad74c31c3119e5c615a7202e5d3e5903eb2b6ae570c69845d9d509a52b2a8f70ed847edd3e9edc396b883870666703d35c2328dae36c5e6c52d308a65600b8b64b5dc387da70cd7494f408b63ff126f2e42cbe2cce898044dfe2cd43475a01f67045ef9e82c9bc0b8d881bff07bceca762900882d0}
\pessHexLine{6bd0775374d206bb12e57c9dcc3deda958074fcc799270aacba1393e059901b36bc5e968b42ac60a2a3a9106b4a168d1c3fc0a61e4d7cde772cb68430e7abceca45f62adad39d0e1666a562e58def661b13945ee4e9f5419a41cb60f821aae8861bc6e3e6f3fad1f4ffca1020f495c8bb5d18fbe1eaf71949a1a7784ca9093fb6fda8923213a6dad149d373af1fa90af9c0a06d067e16654abc9049477f575bc}
\pessHexLine{13d69b19959d86887b088a7d5e794cd83057d1de96320f7e76ac2e606473be7a429730b487c3067595a6af3391dfcd4e004ffb277a9db12ad200609e19c93f5384bde88ff1fbe8d52b355d3f950b6dcd7b9204222309c130afc5aabc13f858a1d9d56a0295526ead653541f86c512b1a10aa2ec8c10a9198ff1f93bb4f79ce4d272253b5cf02a25c823c43387e26ccc752a2ae385327398a827917c64e5941a9}
\pessHexLine{1b9cf4f435c73798e63d5f768c9dec2c884707ec67141bb5c93a178d4e3128590770364d69a6ed213a3890a4b8359c9a3ecd6b677528db9ccb006903eb4845caeafbc6f0c7c49a14b6157c8c4e5e32d6887a748529fc5742aca2b2c50be0f62628b7af4eb0bf7cb6cb8099bd625f1464f7163ff96e5bade45787bb403019f9a644294b459d8e6e318ffd2b55464769c7b553fa3f1f6ede5fce26228dbdd31237}
\pessHexLine{4d3c30f544576042939f4ea088205f5a9c48b05c2dd3f8d1704443b668aeab73dbcf52445f53fdd2f0946e54ed9f34a9508cdadc186a2b900fcd617431af8dd88f1bc8837a4cb0a78269dd69d8d74ee4b805fb1a9ea60dfdf0f2b3d923aeaf10bdc6e1f3123a72cd5e21406023ece4f1c0dcf110f6de6be3331acaab677386eb4df1a9d819691cc3ec3d4d9de2ca76299897943afbe0d2077120251071e96d53}
\pessHexLine{182979bc89e6aba7734ff05930e5a45c9b8f6a52d4c169d9125cc4b612770c83d8b8d599ab4efb97ec46b7f9ee01e9bc6ba7f4c31a9f3f7ee482f470303b61622be90f0f6b35ed54c59a5d22929f3e3a4c738cf70ee17be1949675d25cd6a9abd4053a9ae61f97c978723e3f1d6dc897d7644216a2ca59046b63bf30530f85cdca2bf812f120cb6e830f940ebcf24b428965968a2ae4f22bbe7e5277f711725e}
\pessHexLine{095d7c6fb2172f6ea889b882de2ff0d189948a0e62f26a4514db0c22b0dc8012af4cf5e1f5f3b98c4094262a7dd655f08dd0978835644328100f720929d5ea6cd2f1aac2b518a639aaf28342c08c4271af9fd31dd0660f63edec0d51118d95417fd2e2092f94220ad063f0d17617f4b52c6d9a22454d987fa56553bdfae4bffdf1ddc985f8f25bd88267a128daa1afd34c5e5d1cdde411a9efcc5a916d922064}
\pessHexLine{7114290c7d433143cd332b635cbd9bef2ad57f2d65dedc3b25da11035763d5f163b7d27651bc296bd0c1d214a086e36a916a8a247a44975baa4f883a3c349d3ffef177673c4ca755c42f448ac73d222776edae6c20f823ccdc4d3faa42b9fea0c1a8c56eb6892d99509272d7753be59885b0d81a9fde9f3e8d28c0356d802e443d4b2934ee0a44237ba1f36ba9beeed8300b57146eeb2d757b1ca9da1b1645ed}
\pessHexLine{dab9dc3dcff8d11b40ea9c768852d8d666355de9b1c4dd0f3bb09eb97332a19ac6cd262c100f631e20c3b8761667bc220fa409e962d97e0b3674aed3531483f0d407a6a39b9cf7699abb913a170ad491e7e2c76abefbea697c18edddafce3adc1a1d9d47f95b6ecb8319e2121a3ec4d644685c4ea15315667ca2e8c84c5b959fc4d01686b0e5dab9fce16febe37e77e248ec9c22c6ca7961e988a9d3e4c1b7ad}
\pessHexLine{ac5cb8fd14d2ecd1f7db4a59a7c0817995a8460b3684d2c7ab27c2abef3cfd4a8d7b76e53a852ec5d6863cad0eaa8085a1f153a9d18c804f8b51307394afaf4ae36fa05f33dc67b0fbcc099dcfa3f4655c0bd4b38a20a3a44b81ab08a9458967646d145acd96752c8ce894178b560ae03d53bcc65f3f8f730c13107fc1b70fb58e3137ce30dcc865dac0412fdaa6c68aea69d30a0aafe5c83f88022821e476f5}
\pessHexLine{be7dfbb97fc204f9cebed556c430b0468101d1cd301dce620a725a86d91716b380ab3591ad48392d3751fcdada31311b73ed5cfef47e9cf912895d1b4dc329b7516e8cd947713ee080d43076112e1129ae474fe29a53f0d31be3b7ce358a22edead0f6ef9443ffa5dd7c5d13b1019a2403ae1bb430e1288165c12151a29493d75470c5f1b7280e135cb55be95b17e16dfbbafb8a9f67f2f653fbf3c956c91d21}
\pessHexLine{21117eebb1bba9093a2d88a640ba308ad65939ea1785b90972557845abd28e520fa1f1974ce5d0b3151a18b7051bbf1ae3f35f3fbfa32cffe757bd9f1b8c8f399e48953a939ae3765860781c17b4e3882d49a1487f41cb127d8ee2fefa82c559413aeec2b4f749abf5db4ef1e31d514865242565279ce450331d6e5444717a9c5e00b3e9708d585bc3970abb9d2c34a1aca60331b0fff6e99bceedf68ee0fbcf}
\pessHexLine{3ffd657ef8fbd7ddd66027792d088b2fd6ef29aeb7cb44e5afb5310484b5e1699857f8ee75bbbd4aa45ab1267df01721bf27e7f873dbcbc906b4220e836bee6d356a8f2e8977cd49c3e140d8cc86edb3a9290ad08bc51bc5ca0cae1fb6d1e2f62d6777bcf5dcdd7ca68666c4713409f45f29e0584534d016b8e16cec4b7a77ad05aba24182e4b7884658deaffc4dcfc7db23cc9f61945015c432adb43cd0917b}
\pessHexLine{d2d00c450a91ce132f5b10436396e0bf5835bde8750e4aa3f07a34fe9b4ef0ced2a5ea0eee30cc34589aa2620c0d8aad2ad263ca3bb2ce73f2e2f555535c5e493046ccc6acbe7ffbe633bb87a421ce472d54e8c293136bbf1cc98a7ee974f85672eca3faac6d69435636da5191457fdf16ac1132fcf6ab7782c47d5efa5e8212e8db2279af4f2686421a178dcb452853ff2feafc7994433a939221d14c9d6c13}
\pessHexLine{9f7b6cffe5b77f7c7361bd6d565dd54e5ab0d2e10f964d9a03317111e6a4308b19717725e09382a58e9b7baca639e89f1099ba62ec7b604cb662f4cedb68c487b2b0546f632afdc0979ca06d15caa15a60085f8ec14db6bed0d1afdcab56ccbe6016dfb54f7f597f6d7734b5b43183ad42d5bed22a64302c8c29688f0a28692723f9abd8aa10afbc89507c5e6d234506360ec95c373cc2dd3f2c61dd935bbb20}
\pessHexLine{28a92fde69b5759e37642511fc4d9b808c308d49c2f85a2d0a40b9bc57bcf23b1e46d79397f02b67728872fe5678eec349bc561ac1c863211d2e7c1b8e8a858853902664965160ccc3a3bf37303af65b482b638732b56bf3b3a9197339f76817906c428fd1380ab3fc9c69583160ba10a7f0aba8726cda94b45409f94e6a81a653a61b9506d1978ffcb304f4594f81f72c748a31b77aa8b3237a88fdc45a1d2f}
\pessHexLine{6b9d912e44806918f6ce1371f35847d07f81249379f93cfee9fdddfda0a13482ab1539f4a81ce9c2f1be4fe39ec7a2b4a34a9b7193f369682ad126ae0ff14a6ee9d9b54e973378604592eb38bf26218668785a2b690647a543c31557e704ff73da91c5d5294a463e5549c1146b93b5fdfaf99c4dc4d526aa4566c64aa320a0bbadc640a8758bf4edec900cd57c6841a84ae7a2a92d53558e9b5cbb7e22f7bcf1}
\pessHexLine{63238dd233177f7ba2268fde58de7c86a1f35a8e92b016732da33901ffe52d56e433e00e625f3e97b3c5c040db20fae7ed30d4e3a1322df05cb1b05efad5a3442f8c8024a7d12e4d3e382ad166a00fd05db14f2f17018d3f61244568b48ab5538d3b2c67377e5f05450e941ce9490a281316174acc59694e5f4a48b5be600e97aa9d3e19b28418b933531cd78a944fad81523e4606d4dd85cecd5e28c563ea84}
\pessHexLine{776a426255e7caeff582c16fa1d989c199456c5087602a17747a59f0f24d1ab668646d464fc7b378b1f0ee10c8a8bd34745b23dda8aebd78e42f3d47e7cd13a32a1e9bbdfa54041029095b704c7ccffb2026d2a67174194e446a35ac508ec8bfa8285df73a18cf7eb33c99c7fd0142308f27835ab185168e6f8742dc1cca639137727d2022c1ac186929802bc52a8b8aa74ca3edfb6c9875328fdfaf8698c7f9}
\pessHexLine{82282ae98c25dfcddcc2f50a3ea96239a1f9c4a034624a6f9ddb2d4dcad0014a9b9cd288feadc9bf28727e99c879a844b3c3a01d6b8231163d67e1ce2e70be7027177e5903abb04957cd16ecd1be1958add92828efafd819fffc0129dff3beb808901442d06fadc2104ae27b9a3d3cafb174466851747491b43e5edbece681db6c64bd8202dbcba7718089b359ecd0ba981d6dfc4a8e2350712f8e1cb4579122}
\pessHexLine{0c142795bd70d39c09af376d98de0e671bc5b312ae98c5a5b46f365e6735102008cbb5283f68ab46c064d8087875ae808a15ee765b9b037e9fc74ed442cd2b56e2eb4bdf495b5131d8642badf36ce5878e00247c2b95a2ab2e5ee9134a6ec8b5866ab9b6cc038553ed1717f23593b828e78e6e16b16b9f1a66c861914aa706e87be934d02553a2131b2675898a28948f34a879d244aa73d7cce12eacf15b6b8d}
\pessHexLine{a2456f5c45a6e1bce0b6b1502e41da84f786204e6c42bb8adb2b843832795cb96dcf51ae9ec145f9a292b652a247f581241ab90fa3004ec3a7a8649eb00b36716a62db0b056a2308e660638323f6ba7e22e729bcadb815120d5a6287172568a51bae0e4b6e54d577a5719d116b291003db8442b72251df5d11bfffd86ede9d074d0adfe8465cd17813772bf4b7d52476e6aa304c1003456e7f2da19da3582f51}
\pessHexLine{569fbdd862cbfef162933f7dba79f7e67f7ef8f0ee973a970b8b302e0bd2021ae189517354d086ef54edd5ad19f48d49b0f7b669401de3b1691e11ae09e558ae2787ffaa657adf1361c152ddae8c702acfda31a38f158c28e0c63b1055bb19d1aa0811e186640fcb08db0cf7feebe9d18f52a3ff3c718ed580fa23b4d145e315f88730751c871d555b38fc1aa75f8aa6e4e0ca18d5712f725e69287ec277e718}
\pessHexLine{f0b737efbf3f79cf515e73fa21815add6e7d77bead261adfd6125da11bc75234227ccc5521d70fa81e381e40056b1e6f4c3e19ef0b42b9ab269ecb9e59e7bbd2b322bad2eae80a2c296818cd295765217a4db77ead905b56304432ce22a52c86d9ae18fbcdaf7efc719dd457548881d5d9eec2a44907bce480bb3336031dfb8d6ea3e6220ec56371d557b555f97baf5cf216b1ba660adfb79b13e11fc55a2790}
\pessHexLine{e8cde04d93e60be3853f6b851d344fc3d14ab5d5c9a586b6fa0e9b176185a1a5ff74cf9fc0c5bd029ad0bdc589bcdaaa28236e94b1358ad18fd7e7288a6742a4ddf892c9b84a3b8809cc14c6f0e3d9cb7fb8a9dea390d895f732da8f058df0ced6566ec795597164cc84cf85163ae51ab777c90cf145473d7474a93ca124768c2f5ef27337fe7dcd5e88b16f631921215e3bc4c272a845a86829bb57a519f1b1}
\pessHexLine{cafd33103e8ede4a083a11b9d3c0feace17f7bf39f6bde9502088e0acc89401778c63b81d24a71afd3540edcd7876079e3610c2fb01d8bcd1492ee62632afd85e3fedc157472e578d288874346723cf16395955d10340668f1cc3c157604c1c39a5424984d9f47b654ebef39bb8b8fbfad3c3695c394ee9ef9141c84a7e93e6e6433f58b83d685d71e7137a176b1f520d038740c93e7381624a5add8b53e99eb}
\pessHexLine{fba5f339fa93dedc697dc1762eec4ae3f2ee95f6e919301c2a4264b5088dc7be42db66f11a26bc442dbc320015981965d1eba670474a3f4051277dff3353f14fd40b5161091fe4894e7749118541add5c0aa1347ad1095fdba006a7dfaab08fdddcccfeb70e73bbdf71dbcec65ab90dc052d3091c730dd14a38fef04d32b860eb4e37668a3fe4e4524bf512106a59bf93f34ee7fffc37fffc3ff03504b030414}
\pessHexLine{000000080000002100960beb952e0b0000ae210000150000004d6f64756c6172576f727374436173652e6c65616eed59ddafdc46157fdfbf6278b313c74d2e14c1a5972a496f55a4a4b92445418d6eac597b76771adbe3f5d8bb7b6f85844455853740029e5079a80448bcc373f94fee5fc2ef9c197bbd5f3717b5a82f4dd378ed3973e67c7f8d2e2a5337e2036d1b53eb54e6f16393b5b9ac1f99e57353bf1a}
\pessHexLine{e94300efa9d2aaeb4168f5419b4d557318e6ac5613bd623ca3b7ee7c4f7c3453c2d4992e657d71e7e9fdc7a2707042e653ec6c66452496780829ac9e962a134b800b5d566d1389d62a3b1a9bb6ccb03091babe33d68dc86ab9b4916880ba948d5e28a156a9b256585954b9aa2321cb4ca4b9b496481332cb6a2ceb721a8f881e598cb52a814717605a9b52682b5253e0481c634daef20b31a94dc14730c12dce}
\pessHexLine{2b4dd37f1db5e5abd22c4b9181dd5437b1385da8fa42c8a651454568662c9a0b42adcb346f89035d324670f84a3057b1b8f3d6a89485b2954c95383b7df66c206cdb3c94568d4ca54a61533c32f1404f9f54aa96406dddc299c4bbdf233eb818d73a3b5da9b46d882f56ea03ed7fdcef44fe482ec5cfca464d55fd819259ae4be5f5ca28b7963e9a417a339367ddc2fb50c44388cb58cda7ec98873833f94569}
\pessHexLine{0a2df3d1a834a593ad1ce74a5895d21e77d0c34e4523ab9ac4548cad90aba72a7d4f55308a1fddbd7b776b0d54d5cd58c9c6f22ad621f35a8fa13bf12237a46f5dd72a6b538df3cec5a6fdc7554f99d836fce19ae7f4e7ad2c9bb678da96310c6fc8951c8f6bb580f4752d82521c8babcffe188ae313f1be06ba4604788a3214fff9f3d697d10826231e9a3cd76c7a9ffacdbf12c1bc431348fc627071f5f91f}
\pessHexLine{f0ed4b7cbbc4373e0e58f1ab36158e1b097119df1357bffd2b9e47e2eaf5df4470f5faf7425fbd7e8d85885069807f0c66c53c0cc589582f1f6d2f8f4655ad171292241a33959a4c1181f38ec4171faa8f556dc4fc5c04339c8f9577c4d14b50f4e9d2e2f5118c9e21419710c1129fbc941fd4b24c6730bcf8b96e4a72d6a50d7b8e1c2739a4342b488841c561246127b12270c7424116548a5915c6f7001f04}
\pessHexLine{3b4127f64403cd32be172f640ed0e80d70471e6e8bff1c5eb24f3b4321ec539413cc3b2c969eaf05b1d5051ecfde23554e61e490bb8381d332f3bbd402be92b582b8a563bd77e5811fc6556b67221838e9935a4f1179f3f813a329b42e800087c060e8df23d0da89a11af08e10656a5508b729490ddc2905d10bb15704b9a8079a0f9de62708d39d7504f9eddb7518e7cc2dcec40fac6d7c85017f29167e2f87}
\pessHexLine{3a82d8defaf288f0bdfdc35b472f17b7b03ae660f34023142cb008d4f07b22f1f5afc50a164e9ba3d53bb0986387f9e8f8eab3bf846f7d9f8fb36dca49e34d02037f213916a3108cbc8dc457ff3c435a5119478fd8f87dcf4cee02af231cbb831dfb47f2126d48f6e2318a1b91102f959ecea0066b0a05042777c956c61740929ad236759b2229e0edab7fe16b92227358a1d8c390209e69ca8ccf5c7e442ca3}
\pessHexLine{747cea926670a617a6b9cfc28811e975d6aae77c16d6e6c727f3d07313b2d8a094a35b1b92673670aa5a493213cfcb63256d0b7d104f719aeb0ae92be9644e363317091426b3045921c1191b38051950f0a48e75590b15867103f9d9b5c0f6dabfc79ec080cb64a2913f451cf7e4cd240a85997686b5653accd93728a84e33ee4fbd142fae3eff9da8cc3229da3cfa5036319ef0aca238ff89975bae12334950}
\pessHexLine{632453d4337eaf17e94ea69ae1d46489bcc2e69188bcab1044cda58797d74de484846c502d3941414cb2aa50fdf8c4f78b524f4c5dc0ac51ddc4040f0b86162baafe3ac1ba1dfbd49e83615d22b8ea6c1378c7292874f5a03b910891b80f435f3b225f170a28e423c6523cdce7f2ebac4d402d9f30dc738d8f527c5f597af5bc777efe58da5736a6a2d7121a0fca5970334bec4b24459735f91c543fafb0beb2}
\pessHexLine{3e60fac5fc464985d30a81d737033f0238bb143e3696037a54537d11e0fc46be82af45f895519d321b7a84858749614a98c10b02890e0b24717c4445b438472f8002fe1ac2125ba9749d2199b65c4d280fe520aba78a4881c94febfbf594caa82c9e20503017ddb69ab5780c51f03ec7c3ee3e0bbfd9d8975326a41070e2543dbe60df272a22c619519a643a1238822ab384709f77fbadbe54dba9f1844d0198}
\pessHexLine{affef46ff14651791332e346c207aebef87b12219246490497bcfae21f07ed8f0b6604686772b0e69d926b032b424f64a936f338b74a059fb3c088231b24c00b993b7a75a452dc2fba94df2d55a6027114a5125bc83c07448f053486fbb21d8b582ea38335519776fa580bf287c1eeba8d1ce91061dd7fcc3393accb06016729a6c6b80f2ebd4c39e15e5318acecc1a260190e34dde31dba8babd6a23e0c4587}
\pessHexLine{eada0481b455d1be63bc23f9d0b6d7185c239ed88e668a6d607e3675bd4b35436db1ee855c107ef1cbf381710dbd730d78bb677c4f3776fbba7e2ca461c21d1e26143ec1708f9f11ace0948d56be61c3412b2f4b31a65458e5e8aa33b19ce99c5ec97a89f506bdb99f36dce141838fb4c24512e99806fa4e7b80cad4ca35443445a0aedd37805dbe3b23a1508dbcee04c1243ce130cbb18296c4e2d65635325a}
\pessHexLine{d78387da4fbf33ecdb5096d91e1228730ddaca8d1e2d8cd082f9208324b8e06c4649b2ffea6bd4a0aba797d655d304e80fdb57b85271c221803abce01aad1e16c0ff228261cbc6a6f9754b04777e6f67c7db3a3ed4c5850307e8b5cd5b128fd399ebf186ba6e826d203c8fcf973137e92c45a7ab6171136c39f10155dc580ddfd539dfd539df429dc3d8906e891c8fe776dd21ecedc393385408d3e7eb104761}
\pessHexLine{27f89ef50108c8ea49af721e6de43dd99abafdedc3e1395b5df2c0324856203a2279f535c99022125cd7c1017fa2e6096b985fd028f20b3ab6f0ff56ea79ab3a30a821dcfbaab9ce110d01f401744f2dc8fd2a4b32d8520cfae45ddd447458a7a01b94881c2a3411e122eebc9bc7d0b99b45e9eec6338e0b416ee209ea2ce4706aa7211b9a47f0143a2e64359c9c85619cce648db67d8fd3fa157257e077f5e6}
\pessHexLine{197490cbd5c8c508cff856408e28b0266425342dc0932607e440ce5aba8f30067a38470e0e9eef06a9a4eb61ed3d9caa048411d8682e612609f8f5481356912b8b17bab900bb22718560dd96cfe9eae6dbcab7e1ff9851fd38d6e53e9f0ad766caa8c258ad54dab3f7cdcc7f370e1c9ed0e8e250217defeed10fc42d9f1a07305b66e2f0ccdb8da4bc816807c31baf36a8d27e52d2a55a778d84bf8aafb7fc15}
\pessHexLine{5d5503d42a7f4d17735d3e28e52732e5fba94c91f33afb36eeea8baeef7c243193e1f55a2c1e187cf4037f2abe2f49c6a999a91aca1cb9dba35a49acf25d544f93bf688be8b544ad8f7f4a43778a7ccb804a1f857f5b836c2edbbb9112e5a4c62444df373351a2d0714a0227b371aaeebfefaf72b6a750a7b1691b926721691635011e234e7e8a22fe37e23212e684a74a977cc9b33989ba5c4fabb858bfdc1d}
\pessHexLine{565d32f1fd111b83aacbf0e4ee1ac369cc17791c308220d8b45157ef15c72424a6fd5630e7e7cb20f8b163e6e8ed708d8ca8994522388d5b2b110767610ce3d00bc55991b8deb25d7f80bbc91aec62fd3f25f56f0dd5385c0f1decda41c57092d88373b23374f92282b5f6422fab9375dd4c18cefc67ec2385c24f70ccbb4944fb2993f06911296f46ca0bce62beee9df523599bca1ce997bf6eb7d2f3ad641c}
\pessHexLine{46ef26a07c3de7c029e72c589749c0de208613c0e645ef53f589bb6f659ba23ac2b64504636e2e2a15e3b7bf583def2b569f8d5c91f0108e753a8f2632b7c833604bade06c36e1114ca41b95f05244ae4a79c8a169cb0939a81fba0ca875236e351f7c7277a34c09175ea29ee483f9ca25520dbdf5171a33ba05ddb2ec6eb4cce4bf985d9e6f7f701600646e0d2b0efb8c01d7c60243b41187186f2d67f1dc45}
\pessHexLine{490fea72af87ecf4b90e7c7c9381e6acc7311a21bed0ff076ef6ff0b504b03041400000008000000210082aebe0e121c000061690000190000005045535350726f6f662f44696374696f6e6172792e6c65616ec53dc98ee44676f7fc8a307c10b3c5caaeaa63f594845934b0007b244ccb9e43a19460929145aa986416c9ac5c3402ec313ce8f1c9300cf8388621c032e08b4fbacb777f447f89df122b19ccac}
\pessHexLine{6af5c0a34177928ce5c5dbdf8b17d1c56a5d379df8fc93d7af3f6fea7a39fbb4eae49d6c269397677f36f973f13ac7cf6d7157c94c34b24cbaa2ae5a915499f88b64b52aaa3b911529be4c9a42b693c91779d18a559d6d4a29d25ca6f7d05864b2930d342edaae4885dce5c9067e3d4ad1c9b613cbba8136555d1d6453abb9267aae5874b98499db4dd9e16c9baa78d8c84ab6ada897d0adacebfbcd5a1495a8}
\pessHexLine{2b69605a246519239413b94bd24ea4f5a6eaa847bb4953e8bcdc9438144cbd2af70068ddca4aa41216dfb433f1692792b2ad45b15a977225b16b32f117013324552ab3b3765d169d5849d99d15d519007bb62ab2ac546bdb165d2e18863c29976725f49e3cd6e56625619e2f6069eba658c9b33259c8d2a2724f184e6b9cbf93e2619354dd668568a8374d2a050c5dac129861923452d49bae2d3249986ad37a}
\pessHexLine{2d71a19d25c46c72f672522530e53a81ce96d8bf30f34d26d0ad0af14151659b9488f51a28237e2b00059b16fe266afd56ac4b78ca64533c22e27f21d3224b16a5fce42116bf966b1820934b226a2baec4af924ebcfdfd3f8bbf04348888fec451a71301239d8beb8fc4cdcded2d3d551f5ec033fc14027000745b88ab6b355045afe1d56c95ac45346390aeaec40fdf4fc5871f3a5f08c8d007029b3f4c2680}
\pessHexLine{b8ba912ba0e26a4e33cc8be5524415433c15d1017e5968e1e120debe79a3a18125fd8b38cc4a59dd01b5afe10540bad803900a797505efee806b9ba42c0e88a70371062d94408495a7492b5bf8f093571fc1c0abb5b8a1e1191bc8b63046916b9ce8d66a18c25851e238bdbef8254599c5d6669ab63f4d0c63df32b1d675eb2ed712ec67755de2d2f081d1f8c3f7e2fa9a5a1142a7d4bf9277efd09f68c803b4}
\pessHexLine{9b3569a5fe20400b42c6cd2d2ee49c7e2748445a5854a03eb8164c732069051c25cb568a0ba0bd19f480aaed8c44afaf8894be92206e20d37b94a202441ff05160a333124a585d424feb0435e36605720ce285706b9d25a2adc120f3cf02f44f36ce4d20726b400c2ce85cfcc4420a3cf61feed31fbe153c10bd97a54c3b99bd06bd00d34548b5c314d6dfff80e4384c5190db0e5596f8da83ee1bf1350d0a7f}
\pessHexLine{1fbe81f746824564d6031d78629840b3f6a65ad6a5b509af80d797b299eb5994dca3f9f802717b1c2557e2b33563cec50b22246219dbb64abca6b32508d5c7225a6e2aa67b86008f40ebc8b601650e9646b2801f8789958c598119f61a6d9524a17ffbe66fc5217665df004a1cfbc37f89005806874afef414314b062d702e1f08d0d8d34920a1602f1e41f30bbd2ea0fb1cd68354feda63ac6f4494c3b3c751}
\pessHexLine{8869621460a67f23413d047495a39c7c9dc2c3dc0ad0e2fc99144b021dfa8a29711593d270f424c00e82bc913aef713b01425325ce5c9b16f565ae3a17550763c98757caa8c2bc3814b1cd0ca19915d557f07d3abb549393a2374b80c5c7b06cad18d9700cbf06b8a625da85658759e69b3e0168122242908bda7a258924ca9a85e55c19e2d96b701a341fb1b0c72cd9868084d89cf018f996cc32e5613a8385}
\pessHexLine{32bab04dbd9c1b762378f2a919a901c0c3dc4b004357163decdb351ba986e5f168b008b59a40497d382ea90fd329cfcc547dfbc7eff2667639bb881d8e80351b6e38b81f9062ce0747206010188286ba7cfbc7ff649db4ab9bdfd44da6294546c93751de13f1f9eeea6a0726727f75b527768976e2cb2fc57e8ac6478fb76bc5bea5d6f358ccc997510615c4b81d4c1732660b9c46dbb205dbb00bb661e768c3}
\pessHexLine{68a05dcba366e443edc4de1d9ab8819a45062e80d33234bc051dfda89969d89ff8756715da5e2b5ec5a77a586f7c18e41a7e0c55c9ce777bf603cdc2ea626fdc913978eee2468d7deb2a99dd40c9ecc7bc1fa59f4ce705c2f791514d3817ff5e8ccd3b50b35d5324d51d5ac59d488738dbf9484b35d2940ac0f66910a74c46a4028abd7a4881d6f4134293d3484d0368657d8663c46a4d3172c50984a6c710ba}
\pessHexLine{f3319a5a8d3ea046a8fbde7ca101249144bdd31a07d70a30e1822223df4ab277d3e1bbfdd40c30465bfe2d1d7777881484ef05b500a5759768f15a823f23d1617a82a6407d1fd2144c7f90e61d929d259a1d54926afac02fc94ed14be50aa36e718008ab973e9b6287b9e2b3e7cb76e4ce07626d5b9a4e3f52c49b65f97e655ad354c31dc380f321a74cc770a5cd6e40911a93dc470be0c348edff073eb8d373}
\pessHexLine{b49b8721b5ac782008318580433481f7432cfb1c868af27357b95da30153068424e13d998af7ca4c93e3aac49a89800ac106c625dd2389447e3eca73ab76187c3c5b5a7b81de0e83dc40ecd7e75e60df50f77da03bba99c3ee43d2415b8f76bb518be4cce0d8a22d8ed027de2e40bcb0b7e00c1a3b7c0e8b8fd16974098d5cf23cbbe59bad45c06cad1bf9a82cd72e64b94e1ba981882ad063175d412b85894e}
\pessHexLine{11a53dc671e26a27d3a6fd438caa57497bdf5a37059cf6b2930d47d53bd757371e09b927d35eb24c4fbf1b0540893c66cba8712a328a9c03ce12853bfe7cbd4899d2ba382f81af02620d0f7e04d7f62bc9d9ca41a466a3b454f4644d476a0087efa8d9b4037cedfa815c74f9229baa7480f6f4c811f4963b55fedf7ef016011c08f12081b30f2bce7ad1254545a1d2ee8338cf7610e098d08f6699e37f14ef91}
\pessHexLine{efe674d86387fdb10e269e6c1388e3a0154c32eb9a0444007acfdafd6a052d16fbb9ca43529ad553f7f0f987ef954ab426043fd290f8c44d681a15465f5b3f9bdd6c98d69d5001059c493956ab4d09753cb46db648b25e08cb141bd8738d53fcdf20afd56c5934b5ab70fb8a540144bc695737aa17ac83a5d23c3a6d1ca1c58f8c935f26e0ebcd6459ac441405925386141dfa3391ebd8e9954e1545228738d0}
\pessHexLine{045434ac7cca0a42ed8f0caccd5065744973273b23b8a4260cb7ba59374f3f04f8970772550503319642e9a90f12551718278fa256b36d498fa8462a93b21bd336c364a985d290de241e8ea446e241ca83211b4f7b1c8ea0eae0a00a8c04e5277a084bba79bdade60ad42721cec3d88fd16723ba8c51ecd361c004534313835fd613b91c1031d0d9ba0e9867bdfe282431c34c29090bc0bd03a5618cf094b796}
\pessHexLine{081863b96db0e93166cee44479efd9124224e02b9f5de0e0f9ecf29677113e4fda34294159a49b86f5096ef524dd065c21516d560bd9e0ce4a95969b0c7d01dca1ab37dd59bd3c0371bd6335683710164555af9c6d32e76fde218b7993ec423fcd69934c658fe0c1fb5ee173c32d78e44a34e0e5e9df117c9bdadd100617373dd43e283a1c84f912fcd9242b203e6dc4b281beb88c65b1934604b7e008d32a4c}
\pessHexLine{de749d83829dd3be2bbab6beb2697cf74079233be38d50b7cf59dba4416fe45a34e8c8aab51867a2391d5734237145e37862044f203ea2d91cbf75e1c51cc45698017ea7f59cd37a2e747615b30639bcd42a1ef859b9c57aad2a7c9c3a2eb39bf268c633f0ee2285ca9c2380f364bd9655e6bf5b25eb58fc7253113267b8250d3a7019934d8f753630a69c636c1c5d42943fce12a5d71ba9c201800d66499601}
\pessHexLine{a7acd8c53d88b7fff8ef6a2096fb835a04ed8136bd8d049d336abc971fa8b7cce2ce971ab77d1ead7b1c5d80403c223b4143724c1faf15137906dd45d95330f66e0803e87873055760d1801ae9edefff090c10fdf9c1ad7abf2c9ab633f1495b97b040e2ccbb0618095901c003e17581e3aff88db7525291a786f3dd58e711f9b4cc5b76803c32d978e6474c65c297d7c5413a7bed5743ade72a3056755aabe9}
\pessHexLine{ee41c5d68fbd092cf0a1e66d27c1234adb4078343da9acd2f609e28cc10b02a163eda7779a629eff49cdafd50c438d072bebeb382fcf94620babb788b7eb0aa877d3231fa807dfdf81bfb95080fa51e50b1134f04b05a9685dc0b253550e5bcb0f5a5d8e7307b6b52563c2820e1608f4343acc5c12a40a74943df2ec4b5a3f827d017e54a6ea4f60623439ae2d9b1db533cdb0a4436d50e9fe7a97ca338e3bc5}
\pessHexLine{d24abb115948e43c7645acc75e47084390a884e0bfae32b0dc3eba5cc4aaa22730de09c35ab46651511567d397975f56befd36655273e523e951fb5e683416fb7b3ee8eedd7cd0e712efc97ea9914c11a0ae4d3b68cddb67b79da0bda9119d37118ec633dba9e90726da36e90b1be5a5134f10076287d3f96127c4983c4bae37c3a350281ff93eee7476c17be3b6bb139406e38e084077c34bf484435335945b}
\pessHexLine{4839588f730868400983751c29383b5590469a639bac95b709a64e7422c9be4a9008800bb0a24585fa7d9dc0472e7993b0a6a22bc0f9aeb3eca57c945c29966eba99f8690512826dc16d2d93d61ba2ed927d8bbe3b151b167779677c72e82bbefedfff063efd62bf96c0ef5d2fb906dfcc3610fcfe9f7fd53f9deddde8e636beb9e558e426b1af12f58eaa9816b49bdcba556f0d4a05700d02117567e0a2ec5a}
\pessHexLine{fa58c06ad169e4cda388fa63e3d945bc30bf2fa7bca1142d9ccf89f3d9069c30c17c5b645dde7a8bbda20a9768d7dac54e2d06d87d891038d0632db096b361644a0e5e8a4b8ac19d7697b65d641a82317b79a970a676b8541007ba70d3b1db7d331fff965c5d2d78f7ade306bd60cf59232c88d0492d4c168bb451777d6e23011646e818e75d5c7492a4917eb03b4ba2cfe093bd1c2669074e0800d1d51d70a8}
\pessHexLine{c26daf18ac875cb305c5c83b008e9d5a36fbf612359ba970f390a84d7f18757a37e8e92864e8df1706dd9aa2938833d2ffceb843a3eebd8f3a74fc155e2f9051877d9d3683fe862617e3acebe3f87974381f6df8ea88dbd5a3a5f29643d43428058276d61dec83248e9105747c7b9224b6480e71481efe10d3e7e31ceee3fe30a0d461489ba3a379143b4db4e454b357a78810a374f4c9a0bca3d6c3cdd98553}
\pessHexLine{0b47f160f7ca8946b927f6eba88ceffc09ad35b989545a7669fa7e08806b32729a5743518d3116440f77de6e162cb7c71804fce9b49130c8aa008f6ce9c777c020f79ebb48a119b312206c492bfc16fe661154126a9ef95b87efb5af883dab18273aa7cff7d4e15e35ade0e93bfe7bf0ed7c4a50bd7df3f76ad68a01b816f73add46be393839e7840370cd1bb9040728d6c902cce19acc5bee10db2a484c8062}
\pessHexLine{693982cf233bfb24303476f507cf250f6b374b72c612687cfcbb527eacdddf215d9bdfabfd1d8f004b582ef7a29412413df5b22dd45f7fe251d817fba94af9f9e72096c9aa28a9541aa8baaa41f0c190dbd311646f91f3c0234fba3497ed04bcb2666f4412204e2862c18c2949d04cfcaa16e06d6610cb638d75a12396463e6cd07bf30341ee3a273ddd2fac561ca109aa35501c54088e01d53e8b4efe04cd6d}
\pessHexLine{649b23ffbdbc3451037a6e4bbd0540321f984fc705ac3c1de93c584d19799c602a3317b2db4a521c9acb0790f7df10875b0dfce63b9d42f2d5f2d3c6d10a27632db8bcb5faa6cf84fb30135adcbdbc9c1256ac213a4c2d4c6aa52686ea3921073259694ea9f4133405fae8323487d109464f7e89d73f51a908b53189c77cd4385c8e9e011f625e3c16eb06c26e88e9ed01a605f06eca41d5169df302d3e39b32}
\pessHexLine{8369538929f3dcc2bad8641061d9fc3f4ff6ba775ae6f8a9195d0de61c9c516e43e48d57613679702ac676c9ec819b7ec728c34c53f0488d4e56f77a64d391a339a30d470fe4781da24a8c9fa32058f8644e7f96e1119de1d98aecf4b19d2c7070e749c7715c787cbfca29a20fb67ef6f91ffe9239db19fde17a938e963d8d8d1117b9f5db7bb93edc493227dd04e31b22eb85a4e247015e45058600c480cff9}
\pessHexLine{9d51ceb6f0f6d08c3870939f539aece8a6d8bcb7e975cea8b4bd75ded861f4de77627150e4972ffcf7995360e2a0c0d4583afc7815626ec371bd619fc26b837ca20ee55c6e38452b675eacef73e9f5eeb919a40e7a0122dadad59b735a9f564c9999869b913fd34731b6fc680e5f9cd128d04bd52c3c26e5463a4946bfccd69b627b75b505e7babdba6a6928026a2b5adcd5a151b6ad68fdb2d9734b516a324f}
\pessHexLine{dab9531032a894086a193338eee247fa8cc6c8992c5e9b381363ed7a0739c60bebc64ee610387160f853457687d3e5a5adab24bc3db783a739dc23850c0f122356676a82c00d827e37aad45c4061e509a23861a63deb72edf8362ad8f4c8c60fca5dd862faaa17200e1a5cba2ea0891e0f5e64e81ee334a9972d34538166ee4690e62015b768434126e3d266c0b0a50d2b474704c97864e1383ab1d3ac7d5a3b}
\pessHexLine{9efbc0116d3fa0e572b13011dcf35deea9ae9e6be7d088a35453d4d52f371b4934e1d750aa89061ef21c5aad5fcbb603c67353c2f0433622596259a4ad77d0810da794959d0293f6cc24b1f3dbb051430aac61655512dd680b56bdb8bac277cdd55513cc10330c8cb0b2e561fa69621803fb630fca0bc343c9cf56f2681c6ddd02a9601adbcd06772a0bcc00743cb963f74ac30a1fc207f5db59749fdd691c66}
\pessHexLine{f539fa83a5e6e0b1562e664279cbdca0472f8bd7104a5ff6998ae789f3e39a6a48ff13c82abd7c4fe31d196dbc6fa5cd8ed357c6710fd968820005f0cbe05567b5fa3960fcd48c7f03243e18bd32aa0b14c6b55ee9d1a6df4c132616650dad8b610e0c65790c2543a551d62e710bacf01c455940e514219dc3f874f882a0ca55e323fc81dc31e411fe96e7aa4aec35e916ac656be41ac40da25c3a424edbdc9c}
\pessHexLine{0e29d83aea9b36eee5de7ac19bd5a7e0ceed38793670837a45de6c0ff1dbeb2e9b7dd148f957105e7d5a0d0347562f6fdffc834e54aaa38766be25edd514552b31aa5e8a642a02f9bd02dbaaddc531089d0d24070a95fce316be41b7159f3d706eee6f3f768fceaa700fc6e7bc20daf5fb5011583b7aa699871f1e6adeb9de126e04eba6b18bda19c4ef9f9472f5f19c11756b0f0df4937e899bf0532c226fdd}
\pessHexLine{4306ed66011838bcb2190ac5bd812460251fb0b6b306d606e662f2dc533e78865f868c2fbd5226e8ee4ded0804ac3aefa7048de2cdf3d9c56d0c7ff281da3037e445f77c5e18e3004d610ab0faec0014bffd1898b47d5d739dfa13e9fe9e883d4ae7a5728e5d4a9f241ffc79983e85844cac9dcbfe585a604a97e9203c56154c6778654cf928c1f42d3b4af9aa13f4affacc861bdfba9a50d8a3d50fba6805b9}
\pessHexLine{62c7faecb30a0379899bed8805c4f31a74174d8195a0744f06aa3b558e811f1f8bb6c0b09f36d76dbd282ab8afea02e2ef728b78f79c7ccf7c7acc12b82fc26cbc3b9747a083d4d15d16982c377a943dcc723b65e70acc0716122307a90af7861421f5bc39e3d6005b839c46c92a6c43bc149571339d066acd704dbadebdbfb26fe0d5c8caf053e3d4bb136ab83f7751aaaf6c4c2576833b63c00325ab4078be}
\pessHexLine{a4e7869ff55ab9a18e699a2d37bcd6b95c2f75dbc439fcbf50a95be22ab9833f5b5d134fa8b275f17e79771446f4d4c7e4b0c8dbd78885addb2ebd4235db42b370c9b59fcef99632ce1f15f4ae799aabff941cd9bb064a5cb04e68bf7272c141b2a2767b2e5185a12a6efc978a62580145b72c288ae133e9054b3597648d7b8c32eaf3c6400bba2addaa659726307c5e9a96853ff1b57008d62b89450d99174c}
\pessHexLine{87dc2f84b2fcc1e06099131607b979f746e1db536eb9c9be630eb1dbd6629db474787b87e5f37cbd5552966714fd61210ff1508d8e5bdd7a3978d6e2beaf45b9f816bdada424fdd3f2b2291d8f51abeb735587513b7545b52dee7939ef90877fdd8a4a68ad70ebebe79bc02d3899e88edc8133a6d3f0b62fbd6944a909f5bea4975e12929adac29c4cb56cc65a5eba2d99c7d410ba8188003bc8bbc87275f309}
\pessHexLine{5518211e280a08f6285bea041d02aa522367ec789041515f391aac6e31fdd91dd18dfe168293f0b1157f9eee1c6b7fe9b5a7395c7a2b15eb3cda5dc440b2c9d3c85e9669a09b9d0c875e75ccdca228607c392e42500f95dc7528e3d2d3a0f8f1a8ee6cacfa74ec58ee9caccb77f61e2ff037581ac8e3287b250a1e7e6614910d2f8ec977eaba1eab9277b30ba524d446f4233bc0b424bba02701fe14b89b6370}
\pessHexLine{23399e0a388081b0f7001fe77ab22647793e643b4e73b46f5b4e73b4f6b8078b7738bad18d1e8da9f0393accceda6e6121af27b20393a50e5fea66935eecedc1e59c1e65b21ae31c0d09dc28da0c5c6a621785545051f329de7b943f4e5c27f8a07de0cf1a08874b3e4e6be6ee03363c3e12821168390a66330453c1d9b8701e03b221675d1db1a08c65f816b6a7dcc04660f271b568eb546b4efb6e7367f68f}
\pessHexLine{0774b66e33f9d6267fd5b01ebc9cfea85261e708b8592b04410d6ed2cfc141586fba63e7c1c76eedf250472bf1320fc14bdfc08c0c0f1c1f024e7617cf63745eded1cbee1bbf13ee74bde91c87ba097bd4d0c8848561ed5a5905db33dbca3ab83da04b5b7a87cc5d25e41c362ffb5d1b98aa6d9ed2b56fbeb665bcd51d9d7adfad2e6e54f55379b2a65065c88721a2b23ca3cfeba69163414b045869d2db61d1}
\pessHexLine{dda6975ed49388ce29beead76171d7ce2f740900ea2d6837d83c09f6502bb7a7e9c98fdf30f577302bbdccacb7e1bde7a970ab14670bed9d86e755de38b0b424ea120cf1c773fe3f122b9057f744194bced2ae7db60c1f46c4d4d8c6a1a4f2367e5ff00786aa57e754c686e99c7ab483d7b0cce3261f654da7dd216e0ec376875e3394c536867051352551e023a86da84a8a3f3d0676d980c607cd12d4eaf1f1}
\pessHexLine{08810f137717d87363c8ba209ad9b05c9313429caccb3b8fc872a3d28cec3509a7240b29e2960183059cbfb7f12ebdf146a4f299e1adbec8138123bb49e0d811e3801362235fbfbe3270b1b4b9959a79374f5a734cbb536a98025a7d532dc5a62ddfdbddfa97de3674d7345e7e4bf17387ac8147642ffd224b4f18c7af4fedddfa12329fe6e6d4d1435fded9abe1bd18c7ce41012f83c87bae3c2bef902eb12d}
\pessHexLine{9511b4d98cded128c7ea0e97e4964f28cb6beb27d859b0d5138ef41ec07228c93de6b59894eff00a04b3dce988d61c8da77f9cdff3f40b49df61b993e19ec3e0eacfb19b3ffb177f3af77e9a627457b6e6f6baf5391df04beee47b3ede38824cef70a3c6e7bb1e721c292af20e3b2a26ba1e39ec887983d1039f3b6842cb8ca2b01e600349db0d3fc689ef47c8bc15aa6e9e738e87f7eafad4a509c362baa755}
\pessHexLine{cfe93bdb86f35365e2707a7310dd4eac3444656a7e8c2e2faab461555d02dc80767da5868916333a8bab8a20e92caee80a4094b8fcb277a306a3a34cf6987774cb0e95121b56330e8b0e9d33f2d4e2054cc3bfdea51cd15e1faf0b0c9d0b32462a56b313d75270926b3066ec70436c2973eb6d88add5eee5b9736f82d38f15bcbee4c03aeb0ad6ec2424fa5a0b7d19c26a53fa0074fada89ac77ed84012df32e}
\pessHexLine{c1ce8b65e7b014757bc11461fa5dbe88421fa7fe9555c25cd1b0aeb7735c4c2cf0d432be0118c1876beb34368f788703784997b71e26f4497d7d90364da812aa2cba42f2bf9cc1a509fa9fd82046c443e64dbdb98385f5aa76ff86fe8d8bd3f73a70d5ae5792abba06f8552f7fa426f7d1ccf9ac9a5c673ed7f70894fbde7a0212900825db8ee69a4f1c06b387fb5d69a61b159cd3fcbfa99bb63b4371e15dd6}
\pessHexLine{7a8d471170463e2ea029845b24984f6aa98e049d0fae51031f8e75822addc043dab4379b26555664f8cf86d0bf8d221e36587aa2cfedd4e8e0e3562d6fd19ac6ee4968dc07ff190371742be37a7c432298ac1cdf9508e62a312bc59b1081da32f8edd69ca98d075d78e6166ed9d5cc4b797c41fa18b98300957879fb876f951c81b0fabc6f5c013ce482ccec7ff69269d464f0af2b78339ac0ebedeffecea48c}
\pessHexLine{d4e163ce20d2324e6d49f524229c3c76e6fadd9f642e3ff16c530e76edd52124882ce37148f06fc7dbb3ea47bce1823cd7348917a341b96307a0993f88ba9fe75429fdff01504b0304140000000800000021003af50f159a1200007b490000150000005045535350726f6f662f4669626572732e6c65616edd3c4b6fe3487a77fd8a0a72186987d6b67db4d7097ae7112c7a673248cfc3c0401028b268b24591}
\pessHexLine{321fb2e4de06022c10ccde821c92e3e6106037bf203927ffc4bf24dfa3aa58c587443b4e0f9099ee9648567df5bd5f5554b2d9e64525de56e164f2cbb3bf98fca5f832c9924a8a2859c9a2f4841f86852c4b514abf0862b8ce429184d24f45e96fb6a92cc4c62fcbc9e4db18e6a47ea5068a30dff84926823c2b93b22a451e89ad9f14f4c5cf44926deb8a80c1855a632e00c82494411e02d8001e84722b6148}
\pessHexLine{0e4344e517b7d24c91fb20ad43198afbbc08e7e237b8425d01cc52f88514412c83b50c272b19e5705997d213656e88097244bd92195156475112c8f24adca6f90a09cbeb2ca4474929ea2c93f0b0f48bc39c884cfdb212552c01ee06c90b6491c1c8ac92b780f5bd4c6e632617c6684eddd5805478064823d4d4bf9f4fce7e399964fe46965b3f90e29b2fdebefda6c8f368fe25f17d32d9f945e2af5229dedf}
\pessHexLine{8837e2b5b814df1eb6f2c304f803a0f30ac0beff56df15d37d09df7f0b9c16dfcec434c207e2f11ffe497ced5733b8800f71793d1120ac0a8403a3ef932a86ebdf891f17e2faafc42bfabe179797c0e824c55b115c7eaa96a27bd164b22d929d0fdaa1e9a7a74be0c26d71149d5b0721584b88690cf71e7ffa7b58e5f1a79f00258f56bc86b17b449917064011dc331700e85aac0e0021c9c23aa812d00d9b9a}
\pessHexLine{8c712fa2942e51fd00288c4862b84f0b97c9660b2a951ec48f047641778b7bf12330464c57071a31f370ca34aa337110f10181c6f04d3f86c187c56cb618620968da1318222e090743252dbb6f84402cb9b659f2e94bb1a4c30ea47b7125f28dbcf587a8dbe459fe42f27efcc3bff5481cef3e9540b9f7830ad79ba77259c828554add26b81907425ac25894d5d4913dd03042f8b321f63cc8e2087b2e5b725e}
\pessHexLine{92fda17c5fbd80242d210ea19767f289d89d2376fb12189bdd56f18b62e919498053de0ce2bc919b65eaa0fdde421baff0011013e317ad624af33aee502b9ea571a36822dcc195c6fb8634dff52e45e097b224bce688348e99c32cc00ba1811efd4ec434f2bffe0342cf0ad0f7af6ca62cf443479fabc287b5502b63504e7593f537aa4048cb9915327efc5c0649885fbfb8136f161c3328a0dbc2be01406b79}
\pessHexLine{80cb1be2cd1bbc86ab373333826306083e4ad20a671bbf14e20a9201a0d35ef75943596f969994618a03cdbad63ad37b8e4df02d0ee1ebba9c7f9d87f5d675886ba58aef70e124126b58ef1d2e92897b21d352b2f5d013943b8c771ef6c8763d20db46044abaefc43b5bbab1bf93222e11224938436c1b1987bd018622495cce2f58b4abc39275041d22d1e2aac33bad0e30e5dc6883bab5c034ed4c7c9ed728}
\pessHexLine{e80032952ac96e4109b77e5125441b265822454e83bbf2052098260188e52c2aa4e4073004040709176421b6b038e93ba9249628956b7785370df21dc269fb7b56161691ca526efa63a016f91a25c3b7a6acc0801a8259cf44d40a89632cd8c8c7570222a01e0b93957c09233d86bb80c411b96b79f575399857047e1ad017814eb38f906912096330aca3e889b40a7f7a84524d1cffe76fb780bc957c992790}
\pessHexLine{8722966269eeb8ea6656ffd5955679c502a5aaf1c2a261d95a17932493df78b67d239d049ce40affc6f01cea88a5bc6317a575c28eb20b07703be2aa093d3997990521867c5b993cc8b1aeedbac35f15d618541e04f53681c2a2e5b15059df58cada2b60902fbba7572cdd572cdbf319c386bf4990544fb12fe38155e83d6b10c49589702644ad9161c195dd427593679fa17b38b11ac1ef493c81940b8a91d6}
\pessHexLine{1246c444dcb956dcaee3dfe6db1a6a41b4c18fe34bdabec3e64b6fea12c47e762b7b8db45f3b1c3013d78998b44a3b0ccb976a38607fa156693bb1ea32cf96e0b271eb1f93915d2552645c2bdbebd7fdaec2282fe7ded2fe4ecb028dbfb3a20794fde30946a227e87385b61354111b2a6d877257c89ee5181b8fc760f690ba5d2971b3afd4529e9a248f2307a779b3f9c5c4f6945c1c43866689fd18af1ab3e2}
\pessHexLine{dc950c32269b043f48652a51833717e40c1d0fdf0377d22410acaf31bbe6aaa8a5d7d40450f471cede3b38f2d3d28cc650089988d658e5d7b096b2e5f8515556fbd6464d900f838a6ceb9e9aea0d595e8fe6b1765a6eeea87662ba0eb91df2278f54c5a9d6d6de9c019ad8dad66c2cb85b8a5d425a57711837df54d15e4ace7f7e482a6c63bda58edc507d70a352cad702904e228c2cba4d16e5856ebbada9f1}
\pessHexLine{966f112e587eabfd066924c69e9d9f26e1c8383c5df9197cfb5b8248036918d61ebfcef394e392ae320e4af4f0f127e2f3814c15af4aa0192e1ffff0af0220823bf557ab42eec4e7aa8d387d036bebf619f91c8ee27a61ba78eddce2407acfcc3b458e6f9ebe862b6e5ec21dbd3cadaeb47b88f2e63b530d30552efa95bf3530d744df0c9e64e15f8b29f3dab80ea61df1fe4cf5365f0471b8f14d916f192f34}
\pessHexLine{4225254f34220178f8c4a5ca6b09068711171e7ffa3d142538d7072b52cb127210a971a00fa2e5b9ddd0a864b2a40eaddd01b8f920de3b04c2b545e0075afa7d3f91381525039f2e0d7083207e68fa575a2914df61095b3a0673ed9446ebadf1472ace9074759c51c509887d49b3e261c6c83d35db5f8c33d338809b46a5da64cf0659c760997d0005bf686660b1bf56b508f1036face046cb94150f51611ebc}
\pessHexLine{919c7f308ccc5715ee3f3cfef1cf3e1435f8f7fef18fff8e8f81242a31705abc527e385e2fa8b1736f520640687a7cd1d93c29dfe2aa4dcac03edb12188f80cc804b34eee90052074fb4b207b0751cc61803c284af274ced432a0164c0cc18129678b580e798c972e897a7b5b3a985b103685a1eb164d2e991e2a269930236c07cc80b70318e134155e39e066ff3504fcb872b487342b1f561758e0d54370356}
\pessHexLine{1aa74256759141c400a1e0fd2829807c1d390a4931f3657c9629f588e54a25a737e2bfff85bcedb508319682428b9aa2ee11b621a7d4d8dda9b153e25d8dce7e5b17e0d46a6f376b922445226600b811f6f16d549be4c39051e28307db480f6d2b5d3fa83b0f7447f9c54c3220b0db07db6a6bb1f38c647b18a66c96f8843e51d516b5ed34776d0f5a1b0f8a573b7355d3fabb1efbafc1586a65fb2d3f099c03}
\pessHexLine{2e20a1a6c7e0b82114ffcc7884ef6c081c82e2da3cdd519afa7ba479849268e27796f368f2f81a398f941edcd660ad58c4b6d943cc83401969627c1540be96f3f2b0d98898a9b1bacb27f9d101511f660e7781dcf87bed5977861b6f7b78f5fdc472802074cbb9292df1e2da8bbf5f00c8efe6e75efc16fff96e7ec1dff183b0c79288b612e8e60596095062bd2e6e99a531613a2387d5694c40529fc953c607}
\pessHexLine{2a8d9b084d1db2a7a4a74903063b2333a50407a75621fb5135cb9f946aed8de06f256004ce1d809117774a53dd710155280d73539919240e6e6b432710889b179b86446ce6628575509491cca478fce7ff04d5d03dfea668dea8c28b893994de403e4394b5cb660cb157145ad16dea1873e8afa4e38309648723bb2e40a8bdef52a54deb15a7c2b59a3a3cd94c5f59d36dd3f381684c41f7ea09980a7383bcdc}
\pessHexLine{8a64e723b5a885f28e3a46bd5b01b3f9b9d5b994778b99e95b1a23587953e0f2ca6a89828e776e5d403aa0842439e63b364c09034ef2bb70fc361cb20a8cb81bbf589f0ab7830196ed01e2317cbeee395f60a7f5d81126bb842f7e235be565b919e214339d5907b731e2a430af1a6a64f80d1d307999ba67a02dcab700c69418a8505650f6b8098639d2173e30818fb82458d1385d11b6ef4322d310b5b85375}
\pessHexLine{6376809535665655ec570cc8d9abc1b597509dbbed9617cc285afeef4486c18e512b05edc01ef3903d75601f33c90ccf7b02fac183241872e038dbabc0a3dd7accbdb256faaf93693bf937cad50e740074d6531358a606e08c5923de00dce3e4dca045a9795f7bec097aea6e3fd85acbec1e34ce8ef09ca61a4f1eb741772ab13cd679b329ede4415aa64d7bacd9e21e6a26f674d866c7ba647b8a648d633faa}
\pessHexLine{95dcf56c2bcdb9529a7e73033e038394be99ca3ddec33c77e3509d5d0027deef3426f606ef7e31d1fd387d126ee303efd2325735146df6420111e429281dedfee2b1b80302252fa13a60afb3f21e4baa1bbbf9f5b6de809ae862480ffdbb24889fdf309baa956e5407ea7be5d150f8a7b4bcded1a52acdac6653bd83f869651b707dd1a90570ccb5fe7aa1c79d5390c63b93499295959f05f29473b4f0f8c036}
\pessHexLine{c50d523175a851a2ab77cdee459d45791a3a445f810a4650eae9c5992daf83406eabe7b6472fb53c7928328a02e13cc9528ea3a39b4d7a5e0174e0c47e0ac7f36eb07b86f6dce0fd41f90b8bb78a2576171334b96c98cbb68b70b0bdad58ad66e19d3e3e7f86be4186cfcc036c53f8f97ba053162f96c77f56791f55d6bbd3d30ad25294fe907cf954505156da53bc10c34676bb1bb7f184b6372662a80ed611}
\pessHexLine{a42125026f946f202eb54e43b5773f40873a65a24f20cba5cf183e3fb1ea30a769d7b092fe5c1dd546fde82a6bf470edaa12321b956880cbbdfd568c9d639aad13735c4e3512e37bf04cd81cd879f116fe80c272c1e3163b009fed02532f9574ad8607a22538f03af2b6ac60799be7e1ff4b89a38c6d733fde497fa6dc711514ca4ec9bf6549bac1c4ba408535b79efe06b97e89872f4e21f8bfe9ba2376a3da}
\pessHexLine{eeeda260d7e9b58fe0e4f17e7b4377530fe75030da270df3b5396968edff4cb7baff30d61302ca2e236021af88522f8f963c19cf69e1790058d274fabf441269df57b5f755cf1ff351c086decd905985e9b72c36498616a5f603d49b1494a296a0cded46ff0f30ec0bbf80a9ff2741e772b0ebcffd096c499d1020c9cc48d0ca96a8b75fef9ae4abd6221b0ddb3481ad7655ef0a668de6beda55e87ab015f8ae}
\pessHexLine{d82fc76c2eb44a44f633ca090df437d76e635f178cd4f076cac7b1fd79c794ecb3380307734d43d36c55511baf068d2a5da3896b6a9e774ff9581d52b2426bcada4ce96c35386d55b76bc9ed78bb171ec31f79e771a3ceee4c4cd5a1133a9006ecafadc603c4c3f985013a732db586e8363ff718f41a7b78f26ecea5325d5abd7d63b85fe13b4f21083fc902d53ec223d1e80d767e9252ee8de77ff18007a4f7}
\pessHexLine{d57dde8c9677b59f9e21b63ccfe93b6d935b9967710eb5f9764471e7b6307a94ee990787e32dcf528def5f3507f39ea4a5a49f7dba493ab1a594ffc4199f89ad40b88c3e81eef51ef06a4216cd82a2fdb778bc0603dfbab453dcb5edd6fbac71d613061da37a2abcc6179968b46e5ee3502d758e63a68f4d44941b3f4d5b610a82098ea546b87487d7db2d98833e3ecb6f12754e6c3a6f9e2802e2351f8133e0}
\pessHexLine{9a8dfa6b85040eb21e5b87d8dc20079fec47d46b4eb39e03ce80be87c2a78184b419c4a7ac9a9e4fe79486493f8c849d4469ed2dbdd824c8ebd666655c2b63af3f818f4f2c5fd2f2f1d87f8add2d356baef611bb4fc83f78da3fb4b6a34d20c67de917ea263f23053e1e91a21121a9d96a6e728be13de77a77a4321e6a393f7831fc5963bdf1705c2c919b18634eccff048199d4aa38c66e45371d1113279bcc}
\pessHexLine{a151859dd7de5b356c215c161a1905c14a631ac47137765d7b4badaa30a3715e2a27bc1c5d5cb4b7be558561ccaa9dbd9af176b9e16ed6c93b679fdcde29bf52cce865f4c86d72ab9c1c21af0e1879376b311428c14d38f81b5c28a6321bad5d4c1c632786cf912eaeb1508b18309c452ac22c21635eb1437dbe3035fbc5a4b5514959e7a845052a0d82ac4d96b2630f64044dfbf7bc758aab76f6ef21c16976}
\pessHexLine{f0a9680087f2d553f62b7b9a782fb167d96c3a9a18a92ab0246aa96f174c56b6b631295533afcd37afa6e329656af7ab6468eb57b13e3f45dd7ec81e33549a441dc645b7e3a469fd1b4ea36baed13b4f7d6c7ef1dda7a190716cf3e9e8c6add1a6cee6edcfb22ff5946da9533b9f6d776377649ad833d493e9d90a756390d265ab6ecae954c41047ed1d5ced39d4508dd2c2d93bf362eb259acee6d9a0e026ad}
\pessHexLine{3724f137235a67df69579e7f7e817e4da2d93c23b58209ac20f863162028fb04639d817ed1fd3c121277f6b100321d0d8c063fd0af3e88e946bfce8a6f996dcece67bfa07fb9d35ea769df38701d9be68d31e51d2ca01b46fe37d9d11f94f0304d4d25fe3645eca7fce31353d0537c5363a6a82a593d329778a8f07e9d4315550268ed7edabf664171203db8ef8bf2cf7f2c09f6477a63f474e1872735e95550}
\pessHexLine{cb9acc030adcfd6feed9528ce86d6603ade6f2a667922dd266d22bc08b266186d9ef9f08117ccce3e0cec52f3472e4804253bb4c0669c2dba00043b8c1c719be5ff62cd2710a6a7939f24547fba5a5a67a6e6646ed97f0c695d5f2eebc0dc57efd117f064371402587275ea9197a73d6bc5773d57999c66072e1a85e1711c32e0b9506012a275f0a33548e2514bc1ab9149d3032c2e8965b5f2fe97f161e55d5}
\pessHexLine{2ab26dea74594af01628f7b37323bcb2ded86c3fa2f0c007a6fb53e1e86f9bfcb154765f90d76a66bdaf6c90f01ad5f5e8bd65f556275ae028ec75f931f47e6de45aeb3898c69a27ba554001a9f3133fff03504b03041400000008000000210004e30eaae5060000e9110000160000005045535350726f6f662f496e74656765722e6c65616e8d58cd8edcc611bef329caf021331097d6eab8d2464800050910}
\pessHexLine{d8025637614c70c89e61c7249bcb26e747b28100018cf5d530e0a37d3060e7097c57de649e245f55939ce6cc6c1440d02ebbabababbeaafaaa7a75599ba6a5d7afeeee5e37c6aca2bfe8a56a6c107c76f549f029bddaa9b46b9365a14857ad5aab4644a9512bd5a82a55644db1514d10fc896cb7b4aa256d49b796fe6c4ca1928a4a55b2c25cd75426f62ba8a13657641abdd65552506a4c93e1b796d732d544}
\pessHexLine{c19b7cd04a56254d9a2b2b4756bad2902ab46dc9ac449ba5a4ca604cdb351584b68632bd12cb5ab71f6c7363bddb704fd724c5d526293a950d26dbae84a64691baef9222a237399c185d0c745917aa84cea4d5a6a234691a0d9b2a43ad2e5939d93a01146991e89256f86673a1aa6abb9292628debdbbcb45170f5595025a572e247ccffe6a00d824c0d7eddd0e7494b876fbfa7bfb3bf33f99f319d07445fd3}
\pessHexLine{53bafd23bd7dbb58c857f5e49abf67ee68358fcaa4a6d92a29e0facd0d7df87d4e4f9e9c6eb74d37ec06010c368d2adde571a1aa759bd3ac7266ccf1e378b8dfbca5675f62ff96967bd8a0abac4b059d8ab67056cc7aa71ac37635ab42be6d97a6d8d7392f5aa04a6f456b88a5902f8a6ab38d59ca7d955d1123a60bcf3c55c6ce4484d9b36fb6c56f4788f0b1a5c3c3438f65051c7fa0edd1f2cb76af55a590}
\pessHexLine{1bfa9daed6387fe6469a58447d4b2f9e4fac5f9cf986051aa57b3512265d9c78bee8775283f45d427abc66797a0d830424ea466fb85606446aa4a9dec595c93ac47409cf1d02b3ad1d20f17207eb3983b6b5d1e77c02488905907649b1ec3362eef62fe004bd23329e43c1e8c696458e38e4c94651ce8ad88c480c8d5930826b792532cecd93fd90f2e89abdc6cf678bd314ed1dbe98a18f997e21353f1ec7a4}
\pessHexLine{ae8bbd6f3b165495c1fa46f619ff4ad1e1a7df26a170c5174b664f36a4ecdcfacbf8f0d3bf4509b815f6749477b4a17c236b66d926204b28eefe10c6218a08d2238eae126a01b13b91df7c447e3382ee18c7aa42a5adcaeec0567dce4cc8875347beb02a206d394bb68890a4cbd20af9e8153e1124a04c8a9d7f0ad699e8465e2cad2888434080434f8f61f504c13f7efeba0a5f72533929f253e52c72f8ee17}
\pessHexLine{4e6fcbbe5c4ade4995cb894be94c6f3ddd8b4793bbaf554fcbc7f478d52eb8c9129d17bda99075fee150bc8e24af62751f731ea13a5a15cb92fb55167b95241cca891e275916ba34002c525c8b5ee8c3efa476492a20831fa120816d3378b8b400bd5fc579c464d52268f1fcd2492770941b146cfb0443cf7b9d342d903f0fec8ef6a7719584bbb9c54d994a75a658e8f0ddcf103c3cfc7a1af51d08fd64693f}
\pessHexLine{e7f9e50ad34b9e74b6d560200c12c5fe4aed74db0f1511616251c0222393a65de3a619cc15985974557732c8a85d5a7499ca2242e7164f782e39f3e186bea825bf8e544bfff971e2133b5360d4c84cc9558ad474748554756d899d95bd087c92dd9952bd440bef2af60fd5e5ed61dd079421980f2d1ff27b91df85fbf97ceee0bf3345e7cc3bc5be4e74e3837f6a35613ea99df12c1a5d1f7be868b8c444769f}
\pessHexLine{fdcfdd6b09a113e4554742d3c0f582b717d79f7964c16188ade910bdf713a7bea1f7dde65197be41ff63de9028e21c2e02d0d46d86463842854dd6d3334857ad4c91f5e7408d1cad23dfeec21cffd8469f71916bb6b5b159c56340b96ee5423eef4a1e83e2d8ba46d0e68fc6d9232b83ae33b24cae1662171be1fa185fb31f08c6a3941c54e1b2955346cc1917f823d2d53f5edd4fb491ccc92d00f13afa7ed2}
\pessHexLine{5a7a2f3d0f95278b695b67a3bc13f4a51c9100c9d974c063ba918eb50b1fdbd90f74b7dc8b970948f308da823acb3cef2ce06e2bbcf0c67f80d8b6d1b8bd6e4ca9d1b5b8eaef3b0c59053f225ac32d0d2f83a5623d2bb545246a63adc693486eaeba5241012bf21e136d7efef4b1238bbceeef3ae791bede860ef684aee90506ed234b04c7c14f74b841f8921eb9011b32fb3a7513557405e52709de1fe3ec2e}
\pessHexLine{d53a392db8d4f04ba8bdd09df37a72e9504e87877f49ed86672527ccc3dce0579ca3a3dea48fb125eff343a9cf2a34aeb5183600c78dcaa5df9279820d3e3cfc1374ca0f03a7383cef25bce9b48a11c368b6a3f8b93f0a7236ca8d3c073e77f7dcdc9e0e31acf1790fe5608cd5efb8e4bf1ac3f062e0fdfefb78759fcf98fd7b73fdd759d8a33da6787dce49fb10f591abfb30af544f4dee791fd57aad4c95e3}
\pessHexLine{891e0be83dd0b3291e7398e9de07fed01dcffd71d8e13e602cee0dbed6ae08ffcaf573f37fb4306d99253d001c2f78a4e1241873f651dc1b0a7f52f7ec303bbe7003b658b3926e013b8654bc70a117e123693b292eb471e81f094b601ea9c745c273db5ddf33bdf53bcf633c6e8579c5d6238f4b8820335e2b3585093f9c74c2dc0ac3e17572e16f0bff05504b030414000000080000002100a23e36de230300}
\pessHexLine{000a0f000014000000515241434d436f6d706f6e656e74732e6c65616e8d57db6edb300c7dcf57781fd016c3be2075d3b543d36671b63db3321d13b1258392d3665f3ffa96b54024f92d810e28eaf0f090a6ba31ec92a586ea64c95effdc2ed3f5a694df0aaa14d95141982f2804dbc8917d8293695d1878478cca91d1368cdbb63a353612ec81ac337c0a83563a6f0c6917b9f08fe1fc9662a8ad3c90f43e0c}
\pessHexLine{7ad40ef9085524d60bd39ee4248cca1ae18be5667018c90d9539229fe2c81dbc5618c96e47ea80313a32a89b0a39026a9beed403626c80314f2b043dbde032b4a3758f3cd126053bcc88b963f256e2196146b8fbffa028e0898ac8437f745a5cea7d8533927fd48dafa1badcd312a548b9ffd20f9965e8dac68b5aa3f395f1438cfebe48da068b8214a1765be3a0ebf4197c3c6a725226faebf59911bd830653}
\pessHexLine{685ccb18b087117c0f4aec61ddbecf4eb9af4b3c709ff36d9befd103bc6378bb65d0aaf4b5598748c1e2eecdf8018359facf5f946a1bb9e5e4876c809df695b60364a5b737a5f2a1477e3746540a36d05c974fc26d3e784a3ecb0b56efa85abfc652a3158bb233494595a21b1bae6be8b542466f2571dbd99452d73b493ff7f13ee5b5cc73466bbbd113066ee868a49fde6c043614bb4b6411cef197a6c2701d}
\pessHexLine{e16f42675861d74a319695d139c8008a26fa5b7a3d9731157ff916bb113f03b8067bd880cf9e1ea02a76122af2e06731ac23f6e33143f1228f427b3232d3b2c2f075fe517c4f627928041714b1a735f001f9c99883cfbf2764d870cf65ea1abed7e865dcdae46d05bc4510fd8e2b5d888750d38cb1fe90c8d25a9f178ea83e277f7b7d6ee6781b76a362242fe6ff25f264fe7611d3a31229cebc7d48350cec6f}
\pessHexLine{5d32b9b246476a11a448549347243c9119509658d9b839c7d95ebdcb100dec0e1786a8bf57cfe48c461a812db99e11abdf53073d8705dd46f6cbb3f007d04a1fb1328da74bce5588cc0c59ac409c0e668c0dc873914c70a3fe28ae29cfb577027f8e7c2f7e45c8e2fc0ebcdf4c533587156ba8bba7f969af25742fb3e0eebc31d5499b9abc1f3a9e356cc60a76aee7e2e6ea4b72fe544d1a36aff04a15b95302}
\pessHexLine{5afe0343dd6db889321254cb15363145b22b51664b9d7cbdfe769d5cdd2cfe01504b030414000000080000002100ff7bdd3a67d9000098e8020022000000515241434d5f434f4d504f4e454e54535f564552494649434154494f4e2e6a736f6eb4bd6b93dbc8b12dfa7dff0ac57cba37c2a74f15800250fb7ed26834b6af35b62cc9f68e7bf78e8e7a4adcc36eb649f6483ae7cf9fb50a7c80245e4dc20ec78c}
\pessHexLine{464c540155f958999599f5bfffedd5ab1fb666fd396c7ff8f7573ffcf5c3eb37bfbc593d3cad1ec3e376f3c3eff8f3329847fef80eff7ef57ffd16d69bc5eaf1557197ab3bf1bb5766fd5016ffc33c3d2dc3fff066fd75f1981577257f71ab8787c5f655b0a533d1569916a1b65ec54ce795ca325ffb5a1451d55164d644f7bb571f02a6da84ffbb99f6c16cbf2c179633abd208a16aa58291551056683c55e5}
\pessHexLine{c1d5429a200bfc8d9165a577efbb726679ffb0f2cfcbb0b9c75b3c2d96c1dfc7f5eae17eb37a5ebb80318b2ed22fc1fd1a3c7ed565967e37df1678c83cfb0516e3df5ffdfff83bfcedfbb71f3fdea5a5fa10dc0a0bf2fd6eddfce12febc5e7c52386c43c8f1e0f3cad574fe1dbf677afde2ccd66b3c06c77eecb6ae1c2ef5efdf579b5bd4b74fff59f8f53867c762e6c36b70d6acdd23c3aacc62698b5fb72bf}
\pessHexLine{d886b5d9623faf1bf7a379c0befbe33b3f3fdef0e9e7a35952f05d6ff8f29fd6e6eb9d5f6031b737bcd9c928f3bccd1bf374bf0cd78ff2b40e1bc8e8fd9359acaf1fe5c13c3e6fdc7af1b4bdffbad83ee2bbeeb75f30f297d5f286957a326b8cb57ebddd8687a7c38addafe2fdd7b0f8fc653bdfc8b7ed68cf7b2e1eefede2f1fa61b17aebed5ec230d2cd5f9d06e49f6e609adfaf563e11df7dc69fee1dff38}
\pessHexLine{db40f73b51bdfa13df40ef7ffababa73cdbf6fdcd88bd16e14d91fd7509a5fc2e62efcf3d92cdf43e236d886fbd5da87f50d1f7d18f636b57939d40d9ffb6770eddd23fed158c5e71b467982a9b9872e4926f7ba717e36eb1f9f3dc0c99dc747365c76eb48e15b836ee6196da742eef7a35e35dc9bd5a35b876d78b7f82dbcc1af5b70eee3ea918f02bf3ccf36ea127fba7f008cbb69bc8fcfeb27304663cbb8}
\pessHexLine{2db7f05bffa057cbc361c8a480a1323758cea75bb6fbfd3a609f836fc1a7adf91cee6de281db865c379ab3c13ee0a37fce32dc276397613fe62dfb7318f81130f1b7f0a119fecc62ce31323485f1abe72d187e73dd927e5a6dcd72f766777b5b6eaf66a35fa8ffccfaedb7e09e8990ef368bcf8fd8fae5e2caf7a3523c8ee6566bc2c06bd5cf3bbcc5ddf326c4e7e5b5437c787ebcd95c60984feb8559fe63b5}
\pessHexLine{fef52ea9aab083047c7abe21d7d70bef5e1d249148836ef9a77934f671d005e4e21bdef42b50c18d02e1565f802b60a1e26afdd5acfd3db0be5bd0eb9e69dca72f0046d70bda61c0a767bb5cb8b95f33bddd4f700281aede2cd6ee79b18572888bc7b0996fe0f75fbea7877f84677f8392388cbd5b83fd7fdf6f57f70b1fae14818b1dfb57a8ddbeb16fb6bbef1b4804a9f0005bd47761b6f1f670f2166b7e36}
\pessHexLine{2e1784de3457e55af3db33a4c7b3db9b60c27ee0378db5806c7d80990cebbb75fad7adefdb39ecf58a613fec6befb1519bb463ee30c5ad2fdb33eaeae9463658fcb682107c85efb4fafa06bae1fe16d37c39aa0bcbe52c2aa6c149ef93ce7d4f55c695b80fbf31523b0b027b7e5c408d3dccadcf77c3fd63b1fdf2b76686b7e99def094f179132f22f980346aed1f0f77671ebfa6cc212fcb09ad71a11287cdc}
\pessHexLine{0dfc7ebdfabc360fb370de4718b8476fd6df1b9e8640cfc6d4a7433f1946cbef6fe5ef4b5df4a7f0fdcecdf5ce1fc2060b1c765a63a641ff6e960b0fd59e46fd357c7ff32f1918da6ee19f3b071e19e617b3f9f53db6e7eebf578bc7173cff07b38c9fb0604737051ed9d3f375df74391858fed79986da80fbae83157f6e1c59f3f8ebe66ea7f16e1e876ed495d6ad3dcc93d97eb905d9346335be7f6030e0d6}
\pessHexLine{d73a0e35f7ab6dcdd3d568eb63d2995cb2bbaf8bf5a91e1e7ce4c83ecbd52d38a719ed6342a2e915fcedc3eca320e66bf3d737c9c907a890bba7d5f2fbeda3ec435ed7f9f28bc705b010ede5b79d2f70b3a9ff82b77b7333a8ec1bee36007c326a8280375b869e2137dbf074ab3bbcfbc387d53621b0fd6bde6f304a9867ecd78f9f97e12076f7ff2bac57b75973f395b66d4e7840bf675e74d01a337c335cd0}
\pessHexLine{a7e0e61a710f0a6e1ef3560b71324e320f37fb8d1f79ce995c9bbb7d886a06d07a1cb439927d67be5efbcdbb9870b31defcc77a0a39d277e8301d89d24dd605c4fc6a1da7f5c3d2ccc7273fb37de3d98f5aff7cbf0f9ca4856c7604fc6fbc5e3e75b866b4e76f60e31b77686d176e7f5b7730699e22198cd33e380b70df78f262723101a2ed6b30db669126d6e1caf59b704126e4c23ba1cf0c8c4b70cb88f92}
\pessHexLine{d05e6cb69b7986ba55be3a74faf5c6bcd340b8ab8f203e3e98e572f7c5379d509d0c745b0ec005a6b8a7d1f2eb45dcce13004f1865d6d03aa1da2fd075a1619bfb9916803e93ffc361ec79e294bb28599367743c84bf5637fc6c0e472b73808b7f2cfcf64b123b86cbeebff23f67480a4823eef2f96e472dc7219bccaf3947dce797cc732a6e765c7ee3ae7c482aa67596bad339b79da91e051d0881290c4fe1}
\pessHexLine{634ab398c57d3a139e373408f345e5930e799f6c7473e2b59979d4d9a2fcc7316f8f8bef0058dbd7bbffcd2c9f6f8263bb68c1fe44ee6a3fe774b8e74786ab6f1eade1fc0451200866f118fc4cc3cd83785a9ae386c8ede5603745812e87bbd947d9c1eb0fe1f302e069bdb9bb81ed2ec6ba5ad75e0ef514ccaf975a66e47146389a939bebf9f503e3885cefdda00f8159854d81c32d9bf8f3e2d1cf723ad039}
\pessHexLine{de1c6c763ae2ad9cd6c23389737761da9b0c1dc6fcc382a752df1bd0b0733c671cd299a7edf37aae1c276663ed46bfdbf23feee1c8a7a2949bc67dcbd8d8c7b07d7e6a426f378292d6703c679ae144f2bdf9ce7382c36a5e7d7c7566307f5eac37db7d8e9bbfbf41882e7ca337ab10e3c22d98e565b673bcec01866de6c361afd70ffb136f5665fd657d6d006d6fe30167e6544aa7e3dda494784ad53ab50c70}
\pessHexLine{5f6f08f4edde6f774adc9c83de0668de9af5f2fbcda324b19b0d28ec156e23ccf38f380fd4faf0fc78a8545bed8bf46ee7bdf6b0fb38dd0ca3ee867cfbf85b58628cf9a2c467e36eb8c2338f78ede1a359ff028c0e41318935bf3426ec989e7c8389381f7b070b66f327a9750f859030b7b746a41a97fae7d5f37a11d6cc5f5a36e79d738c3a7bfcec4d636f77c2ba4fe3bad1a8770e4edcf1332c5042dc3787}
\pessHexLine{fe9bdd6a9cafbd42888bed6c83fac5e6c96c01156f1cf423cf77dfad564f771b7804ac7d9e67b487f0606f33e4405edbf56ab90c6bd02c2150377ee9c578b76bd2d690b7ead08fa9a0a40950cc5766d21e35b18d592eef793ebb9967b89b3daa941302aeb909a9b546e1b75d35c61f1fb7e17358ffb413abeb5110acc147e6a3ed03d5bfa6ecb4dbcccb71c05b132c39d84eced37833d4fc5c8c77b56b44fffa}
\pessHexLine{c050077d74533df199296db944b74628cf0cdf47f0cb766d96ef984c36974d65c6e6f660ac56eb70ebc82c3b7bd3047ede2de2366dd70d82d7355cbc36928cdddff7b7680cf2c1c4dd581e773a2a75e966de21f7e1e91b51c9c5b8093fdfc4fe0d348579da45fb6e0bd61c463b221ab3bef55313ffdc61d48734e2f502d93fe6edb19a1341fc23ac0d14d4e27f85f9249d91901d1afdc73cd8f61006fad93021}
\pessHexLine{e897e76ff3c46c2e142935deae886386b7de75baf99ec24cb31dcc6d76da398d7af3cb52eded596d975172fdc25e0c761b44bb18ee29a1b56b3b855c0c1776aef8cd3a7e5625922ccfadbaed30d80395dc3c8a3c99c5bddb9ac2bc372729f7ea227794c95d71d20c1335b9fa6fd8f7ab494ebf5f3453325c3d4b74232dcade3eed99e2160c7fc2afb30f7823641a5b5d9ef47d9fed656fa969397dd31f03060a}
\pessHexLine{7b947bff787cf137abe5f3c375e62fedfdfb359c69b7bd8bab2579f86971a56e39190cefbe6c0a6ed9f3ed569344486f1e6739efb9bf29ccd2ca57e33add3b46c397b3944bde6fb060e1d6956247c030c7508b1390d560825b2bfe7755fe89936f56c367c3cd10963d7bbff5facac29fe388ac10b94f6bb7990595d1de40f1cdf0b16703cef0b127199cb376bb09ffbc6730d3b367dded5feea833f7a1dc4677}
\pessHexLine{c2a4fe379d88dfc2bfc4a4ecdf7f7e2b30cfc8272b3287ee48af4ab724cca2d59669a47fc1567581b87996b4a9a6ff3edbbebf6e57e7cfc950bb1a899d16980319ff23f5579c096587352b9ae6196caeae5eabc7437fac1b753020cdbd81d0c127bef1959ee130b11fe5cd1dcb767dbf6e57b3db05fc892dcbbb6e01eb7b93dc5453fde3feea32dab3911e9aa4fd5b8f4fce463d44ccaf4597a7c335f06103b5}
\pessHexLine{34c76896dc968e2f661b6dae5763c9cd2d51a6d3d1525dc27cc3a502dcd918af196d1efed831f12d3546e71cb75e3ccccbbdcbf97877be1d4d61fdd9767401a76ba6ef3cf4479f67b8f0f8fcc05ac0d95e6f977b39cf68cd36ccc46c66c164ad196dcd7ec46b931ece86e3f9c2bc2fb81f71c6179cdd1e12bbcdf47e044b4cc49a71050f43ceb684963717cca5589a548379e463f76ab3a9d02f4dc7bbb93eb5}
\pessHexLine{018bf3a9e454a936d76866fd704fd798dfbc9971f1e6d959d334e2bb7766ed67dc8a5b1a34776cc62c23edc39073aba9c3b8b389c761c42d0b3e6759c57dc867e66f87b366d271db2ca3c574d4bd99f58367dc94a6106c36c590bceef9de6f2fc95727f09c6f06777636bde018139f5141afb7f3ad9ce391fd7ca3f14b671bedd0686bb6c57bda05c5e6034233a2e6ddbbcd84a86e4bc5381bacb9c9e0dab4d2}
\pessHexLine{0baf2f250643609f97b37c6abae6c3319fd9b859065c34c7d133bee2e7671e53de94c4d435e06ca2c62f5effc6c29f78bf53a6b30e3b57b8eb30606a48368fa34f7cefef1731ce2229a92dfbbdb93671e12c1ec7ba4af637b8a1955fcf88730cb65c7de539e86ce33545b9738d665296f45ca33d3c7f9b6f2cb3f9f57eb9789873b819754b1a6f3ec3d688c47ac60f5e133ece060a9ad1e67bbb647957ebed8c}
\pessHexLine{3183a7a61dcf6c3bfcfcb8f8e773486f39dbeb856f8bcd3c0bb85924c99dededd824662ef0f26db56e3677a66d482dde9b329b737e7ea1b3d73dc86deee86c1aefe892cea5020e3917b37e76ca979bcb8be49184591bae639cfdb331ead567dfe7e76aeb54aa32ab3edd5d2db699f330b13921c6c8cd0bcf3be8f366aee56cdc9bf0e89f983a31a73f32e79871b978baa91dd7f979056b496ec83739e7f34dd8}
\pessHexLine{de7f36db30df68f37dac394d299a6ddc7d65ff8d7d16cf772669f219bdbadd88d727ba740ed77cf23c47f1bb9e2c4bf3798ef1763d5e0e7d9253d9d44c8c7e3a766a2cfcaf1878fdfcc89bf6e6924e9ec63edefff75cba280d746f972bf7eb4cb9182993eaff4dc3cef3c9f87935e7787b1e9d4f79ec475ccf75d6761c70566db4b313eefad28bf30c97654aa8dace662c9a3cbed906dcf5d0bedfade79c5b33}
\pessHexLine{63f479af3317b30e376b149a1d4e7ee466cf1b8f3e0e3b7b64fa38f4ec31eae3d0ff0a7478b126370dfeb359bf79deae623c78bc2efde72db562b7dc40fbc3bfbd7af55fbfc33f7ef835ac1fc3f29e2557e6fb0f18027f89bf6e12f05fe5795de4af7c704bb36b0bff8a7dde5ee9327b85b9984dff2a5d2f1e36ffcf2b29e4abe4f16d1776195ef9e75d15d7abed97b05a8787cd7f3efe29cdf6aa99edd513de}
\pessHexLine{1193ac1e77f3ec47ec9e6f37cfdd7f3e368f2f1e3fbf7afd6896d8b6cddd1bb35e7fff29b08272db49d0b419796dc372c1aab743b1e5669cfaed3796a18cd31ddb5f8cd3eef2c9c7097797e04d263c70c5e4277e8f2d9af0752c197ded7a47de31e51f603b968bc7d048d1144a76c69842f771bb7e76cc209c42fce90b54d897d5d20f11ff297c1ffa99d5bf43bfbf0feb87e7e6c29d21b2d4409f63b1a67394}
\pessHexLine{f03d54ce285173d920a5639074ca82fd7db1a1b0fe6c1e16cbef1308531bf7ee69bbaef8ec5be2beeb40c789777d1606f8ab8b9c2dcefd84d73ede1fc5eb845f423fe94bcf6f697dc9131f99f630fec04fa9177ebaad6032716a3230811a98631ad5aec7ec38f1b1d5eb38edbbd4b9e2f971c222ec6f4d1ca74c1d4b0fbde4c6e9d950743385acb93e78da36b42e1b9e4c3c4d5a768d6f2710ee6f4599427abc}
\pessHexLine{686202f5fefadc89a413bfeb606aa7bdc507e317cf9b2974e956b20984876b5aa6d002f66e92369e46dcdcc83085f67023ea3871d3441c8cbe994a3bed254eae927d01f944a96746d004aac3d56013688f77a38c13a77b2e27924d5baf7613ee71eaf635b2e3d4874b56fa49f9d93faecda3fb1236c3546fb09a9fbeae86891a0b324cf317e79e9f30e3f761b29d621b264a1bdd4ff2769d220d1fd2b5ceec94}
\pessHexLine{3f40ba07ca635002bedb6b0ffb00f3334834619cc6071c2469357f1fa463307390a0ddd5768c7068d55bfd702611a5f65d93287b01766743b541cabd4d9a4434ba22238edc9eecc3f3e3e0efedde8ac38413d42dc9c8fbe354fb76938354fba6f54354ad2b5fc7a8d8beb39fe6f7ab954f01897e928b7ba1c74979d9ca38d5c09c675d43470927bc5b471b9f7ee2935b42c6c90868f1eb38e1e1d29201d2f316}
\pessHexLine{b8a3a4a9bdfc38d5f812755dee314a7dd2c77f9c7a1ccc76b5931fa71e9185933b32279235c7531389936c4fa41df1784fafb99c40b7bfdf681269bbeffbe40726ed58ababfe28eda1a1f53865d2c013c926adc2149d7e7ee7c228e5f1ba8851d2c31da1fd94ad0bebc7880ed7bd0f10e283877f6d359b1d269c20e924a3de1c1f6c9a2e7e9ffa000ffb047b6571d24f659cfc472cf038d59bb0de62d0a1153e}
\pessHexLine{90ae86221547aaa639c8386583e17bc38927b46f77a72053481b2c3e81707cbbf7a43f2fc2d24f98fbf72c0e18271b75c3f684a9c5cd14b226397fc21b3697178ef90c47eacd041e6add10364e3c0eeaf794ef99ed39916ccc9c1d885382c24409da65724c267c0143d1fed9c148e191b2b13ac381e173ea615b71a41e456c47d2cd1486f9c0144476e09d463a882b0f84cf8f9388a64d3b7402764ab873a326}
\pessHexLine{50a63caa2974bbf39329a483c0f040c6466513c87649c0d378684f3d8d875277e4c9a4eb293bf4fcf4b49a4298d0c1660addd384b7fb948ac8270c47843bb292fb0b4d275aec2ef2b7ec6e38e1997477ce7ab1fdf210b60b37f18151f87da05e3f0c8700f784a316a5e3f69c09d4ecf2376604dbb4e318fd843c8523266ce4f915102f7f6244395d3ef561b59dc836ad87a6edd59b76d7cbcd74fac97bbca3df}
\pessHexLine{dd1635fd8174d5f438f94f4d5dd384377fbbf81c1e533ed914e209e6fbbc3dfe04d2a653ee9f57eb07766b9cb8a7bba7c6f4fbbe17a40f53d62da5514ee4df443b75c31371ab21e5c427a60b6b835a7707f653c9e181ff3a45c934d423a738a7c4d3e46ce7e84ed5b53b97779a0cfc995db2a6e8fbf7ed8bdb5e48fe376ca999b23fcd53ef068f7c4f69c761d89e9cfbb293f809d43ccb9d669cdf3f5b48d7c4}
\pessHexLine{6d9fceaad3f5f687e68e96511473463e8d3f1aac390541340d7fc7e9a6bee7a7e3ad24d38c5ebaaaf0ed6fabe544e59be8df0d464cda948dc44e249ebecf27e4bf98cde6858f4c96adf4d458a0f0409c40ec44a63edc203c91f43fa6b0d3a47cc093274622c62717e00e93edde7370b0cb5bcd07a847b9e143780a401713f8a65178530893dc8e99de866ac2ba34848369620dc987c178614333a62b3a2f249c}
\pessHexLine{463e1c274df987bb10733f55d28dbb8b4447a8260582dab743b4a99af85d4a73fe71b1de7ef1e6fbc8cfaf979f57c9491ba1fb71f1384671c1181d446f9a3ef923547f309b2f23247f247a7e3cddf20eb2f7ecc1ba1921fa10b690b6b305efa03b3fd4ed20f9748665ba48d667e7e82d9a43ce209c833085e6c7d4596e0a6523e6a3a48b14073ad3ff1d84830b7b4cd27cedce53c53bc97637fc8cd29dab8216}
\pessHexLine{51fa486abded62602b8fdfd781d93be9ba8e0d3a099b44aeb42ea3b41796a545b53b327f631e7dca74ba8c200f107769f101f2ae50e225795ada9fcd623d81ec2c267a49c571ce717037554794bb9bf063f8e773e8d7057bca949831fe7e89ec5ce95fd21d12fb992a113613899f2f4279fdc4434ae08c94a77e1347bd48aee827ed3a11e9a7a6fb7416361f208698983136dd134f63ea435dc4a50377499c42}
\pessHexLine{77e39bfcceac3fa704eecd04ba51d64a54d3446e9fba322e7549e15c9c595fd2916497de324e787eeedb41c5b4835d15e874ca418cd041dfe15e0f3ff076dfa4fb258f5ca6650c3f7119bf19a69f2647ed27189a994e3d8da5da4f7cda5d26fa8227d6c6bd64820190b32fc761f61ec36d13c8c625b529164a119c298417894b3d841379bca11d937f3acc5324005fbbd932dbb87fc40e8fe3f2d726adf95daf}
\pessHexLine{289f907d4825aec394e761934b8a2654384cb31787214b74463aba10831b7a4233c04afb4c21500c6ed32e3766c03cb7289ab3b3efe3846f1fa1ebfa0d689bf2db00a8de4531cfd3c2db140c450e02f316c5c8eb1f090778a34595ea9bc6c92ecbefbae986704f8bec7dbf156d510d038744f8ced8b0ec9d909678900232b6f0cfc34edb9e661029ee880697e98466c48b39a11d62ec1de130d6db11fdf5b91f}
\pessHexLine{b37d5c70ad87573c29d511dbd9947f0edb3f982e1fceca0c4e7e7e7e6455b61fdcba7f2c1efdeaeb1bf3f4c453c1c1c56c93eeb3aea791fe16a64c3f083fda84896527d07d084b33e033b74919189bf28e9731f95ec275bfa23d21c42a0e6ae513e22f8b7e077b47985ab10defe1902434141d397d1734cd99ec660acda0f96c2827b0c93038686846e4aa211a71bc1aa25d1ddd6004674749611da4e84875b9}
\pessHexLine{a0d957809de0bc331fb0fd53ea13f1fa8fbfefce45d9ff7ab9f2cd2ffbf028d965b5b9082d3544b491db671f78ce78a6161b829468d1acd01f1fd3adb217343f2e1efff0ddae17fe47833578f4a3049dd0f4947202c9e5f9cdfef7bd0bdaf8605d148c62757868ed9fcfc2fbed9f00c77c6a87314a30f8192cb4dcfd7e69571ba2d52addeccc7f9ceacd939f9bdba22ebf2475d2384f316e7ed9f71449bac46d}
\pessHexLine{dfa4ce22a364ef81949ed6ab73fc754e8b15c0d76dc320d13a1c62796374fb92db2e0e3ea1fcc96ccd00c577c7d3e9cbd8dc29d94f61e3d68b27ce06fbfbb8394f9c3ba5debbed83efd6a0932e9d7446b7f8d665244f899ac62bd316a5a11d9fb8a19bf0b9a9c8be4b51b429126b8faef3f85beddb5e98e580064cc2f1e362fb9637a176eab05632d7eea53e9a1886c8f8fb45d86047940401f37da4e6ecfd9d}
\pessHexLine{f2bc8b96f7d37c1b1ee30232b47fed3eee6853b438f3dcc339213b14cf76eba01d59a3732f4ec12f49fa55de09598ff6ded1ec3578e781679b90678e8d42eadef944f48137d19e1fc0b4099a97199d2cf5cd19e0c4235597f168fddc6f40ba88465794d4c3eb498a5451de41b00e07a87016703910a45e1df89b010501aab7fe73e8fce1d2d93bfb6958991dc83a1a281d285872bee87dfef0eb9b2f663142f2}
\pessHexLine{711b9eba299a53ebae68c78166bf5743bc74a4ba6cc1b323c17203beb44ef23ae5b7d994d7cfdbd583d9764ed550405bbd866aec84892d9a1f21969f0729faf4d58e60f56de8b7d7706f1e7d2fc5e03736a6bbf7e79fe0116c37bd3f0fec5843b0b759232b90f261d6832fbadfd95e82e65aecd0b10e0d3a313d362cfdfa21f83e21d9fd3ec8574d546f2fec3f7608c205453f1f5f907615ee7753769bd653b2}
\pessHexLine{ce553e23e9668a53a211213a273e6f81d149b4c1468e92bd7df49f566f3b18fe8c6ce202ffbcb067e9d95d444d8af318d5f3726c93ba0cc129c52f8b6fe76d963aa8de1fae951b233cd8f109dbd49bbed643fb17f0db324c200c634bf721fc777013666dc28353df31517749fd29d979cd4d17c97ad143d22bed3b60779efcd149d08f445a94d3889e075fe7a23afe48b08bbcbe592d1e7b666842310304fff8}
\pessHexLine{b2baac1e697e4e0a80b6b01b0c1f7eef4493cdaf2d8fb47786e1784907cdc0a2b688a751f540c586a4419eddaedb91e263783030676e3340d38d379b13a08edcf9d6af983f2e3a0476c83d6efd76de26e0fc77be5cbf689e11f6ad4522fb253cac3a1cb0f4db01be0f4cd5ac420fafed7e7dfb9b593e77c7177e1f5650aeeb851ba06142e22fab87f3f6a8cd6f0d870d59f90349b744363f1f832123e38cfdde}
\pessHexLine{a4436d171d2022d5e3749cba343f3631d4ce8cd03601b177d7914ba2d9c7552679c51382300dc92eb9af4f2e774400f08bbe117852d8651c9a5f9be86f7398d4b9450d592200081ffc9cce36a3e9f777fbc611fd5f92da0caf93d0a7492e087ec1278ec43b7fa1e0b0c1dfb7819f5254f3f2f75d46c0ea5bef061f52011a9f7f846ce7ed7d5c2d7febe0b866d99b206e3f57b7a906a05043b60fc576598d138a}
\pessHexLine{de37df53b542ab033463afdd7654370334dd6c77fcbdc719d9119cf82d7d543f2fcde74fe67377f4a921f983f1e6a10bfb363ffff1d1876f7df1833d497f6ba81659232a5d7df72e883ac3d12704e7a7741714d3de666cfd1ad91c1baba1ea3be569d34c9befe3b69f0177b57623acbca7ea76a91b9ac414bfef9fe980177bc56a4731c4c73b926ec77547d234146a2e54e95fe4bd221edb8c3ddde05b259aee}
\pessHexLine{30718b626caaff2fac5743efbd2bb30dfe80372e699a8d4aa7853dbabd4dd2ffeb21badabd5f0dd59be5e2e9a9cb24ee7f3f46f2fb48fef21420c17ef85d3fac56dbde1ffbcf080e04896706646547877f0cfcfacf67033dbc5af57ecac7e6f6b48b9f5340932d813ef705ee924f775eb172fa4be7361c7e3def5c79faebc745e80838c2ae5a63174b46515c475a6f7339c233dc8be78793b3efce5739128efc}
\pessHexLine{fcf7546c3548d4d759e284a8751e3e48d31b736c13315f6fd329e07baaa7a7f5eadbe261d08dd8d1a683b091577bb35a62e1d389502a4c79ec3ac93dd026b471996ed741d407cc7754178d374e7efcd6a4d78d7cdece1dea29326c53f64281ddef3b6b38f44efbf3a7c37a8d10f27506076c34ed84976f08fffaf3a761828f5fcebaa59d90348a61080b9f52ee767184aa59b711a2114e18b3fb6764dd867f47}
\pessHexLine{d4e48b8e324e02083d8a7e4fd25db9d82619d8917d793a134afa536dce88475f3bedf0883837eb33464418f64bb7ddde91ec80718fafc35857abb1636f4884744da253e74fc1374e7eff21e287b4324db6c9327cebf8fd6b529bfd2ff0f5cd17c34b89c27a88e6080f3aedc129c9c040073c3440d308cd28413f9a004947638ab39f7a50d591a087ff8f044398e94835f01d033f9169def17af52e7bb8fbbd27}
\pessHexLine{8bed709eda51ead210342d1cfaa169a390761dc92f57a081ed3d207a2c2f608ff917f42e7b7eedded563a48b19de5dc72d4d21f78f8bed319faa339ba4a1fb531814cd8668e0f9c18721ab9d82c21fdac7d49704db84f4b6df1b77b96f95f7545ded9b4f29fae2c60782defca403c5fb1096c3043dd1e703c1e114f6929bf69707f424ca9cfedcef191ce97ab6e440b053e0a30454a9cfdb304a37e19d7a8e0f}
\pessHexLine{fef6b8a6fe1f8cad1f6958abbaf9d271de7624e9fbf6d32c9c1ebd714a346da8beb53ca5faf8f1f53905865fc5bb7e39687eef3ec16d7edbc59eda3fee6e8300a0783c0fdeef9d83e5e7bb23c12ea334950274391fdd0f25cae0f1f0365d1e76f7a3d99c2ad1a9cfcd32fba18b39fe0e1e0a6c86bf6d948e4e132f1fe422fb7be2103f2dd6dbef771d3eee8b9eef4c169b38028ffadf2f6180ce5d8e6b9ebfbb}
\pessHexLine{b85e6ee228fc273b605ef1e85f9fed62cb88c245f6d2c4013e84ce1671939fee5087139ffdf8d53c5df1d83f16eb70cb96515bdda58329909fb5177ae11007febff24bce86b9e565d231c185d3fb92210ec2f8dfcf8fee4a76e81ee8ee0ddbb92c9766de513b8cd6cb07646cf7bc8aeb25a3fce531ccb67087b12efb825c35cc2fcfcbede27aed7a3ad82d927e3ad2c767db7ce0d543dd20282fdfef8ee841f7}
\pessHexLine{039ce5173cb2bceb3c679ffcd0dd6b9fee48bfe9e197ec57d7303d377e8e0dd0e17ff43fb2b9ebcb0f187966a730939330d3189d25392f19221d986c57eb6b9fefca0e7dd1f3d34d62f7000949ecbbb35f3b4867ded3d0002f5db634cd4b1ffab860f8277d20c47a7b7e9c34f8e824d37ea4bd8695d273c93378d1132f5e053ef452364b0fbd9035fe14a6a8f69722d753fae94af2ec39fa6f2f7ebb17acf5d9}
\pessHexLine{832f10cbb3275f204a674f9e87b14e1e5aa725c0fa39b7cbb8bf7bfbdbd0fb753cf0a7c5e38b26d8dba2f7ab0120d2f1dcc72f6719bd9d0f1cef7f4f36e805f49779cf931e482141739e0736f2e8dfcdf279027da34fc7f96dffc04fe169fba5d9c18b0b83871ef8f6343e3635c048bce38474daf227d2fdf7fdf92cdda8ff897141ea26a7f3b17a1c54797d0f4e01163dcffeb4309f578f2f9f730aec3a79b4}
\pessHexLine{a3a5ef28f1a8eeec7ce8da57bbeb08ff773ed43805771d51c609e4779de5ad2f7a70f2b2f40ed0d349e065834c669dde11262b8fb311d82cc45e04ffa73cd979cbccf083763179a1a7abdb5fccfaa2f54537e12455b553f72f229eaea74601d59e301d504f54c40ded31256de203efa7aceea7f0b899c0550dd9c4f7dd11775e0937f4c0fecadf51fa9d161af3e2bbc927ab84eec71a637bedc3e31e7ccf00cd}
\pessHexLine{51c3754fddfdb2f07e02261a7a1862081febdb95635cf67b7bf1c3b7bdc0c7e7186f7cf8b617b8280c9af2ec8bd0cad9b3ef82892f7d66d491ec7b6eb27eec7b70ba85ec1d612c08303ac02fc6ad572f7e7eca59cbf8a3779747ba2f1de1ea4de8be6dfe654f5eafd8baba41773ec733a28e2ee02d5ade1cd4f3d3c191dedcfdf2fa6f774d67002cdaef17fe317c8790febc5c3c5df76cd3996cb1e9ddffc9cf}
\pessHexLine{df75f7d9b86aa8a163cbe9a38cedea849196439c35f2fce099c9c8b3fb96a4319e5d38397d88d490ef7ac6b871f1860ee0a73c7a13533723dcc044cd0057adfe1f3e7c3c2442fc91d7175cc140698cd4d8e23a266a3d3f7c243961806bf980435cd4fdbde4b9bbcbd61e2f7a7ccca28c8f70f3a7df9d37a679d1c32c35b87afbaf565ecdc317393db7b0f2d070b72df271e09bbe379d020f1f4b0f3d7ef8985b}
\pessHexLine{588ecdc96f797e7f987dc3a309a9dcf2fc351af764805b98e14370cfeb35c1d84531f34b46d8a4a39c6ba1cce930d7aec771845b38e238ca956ae8a2046de273fd4dd7260cf0e9d39faeb21be9b9ee12a9894f5fb35b7cee2a1d9d1e5cc15b7d3de41f0f3dfd97dfc23a2e4f2b375ef8e85dc7ad9c1387b8e5c9eb649ccf7e7cb65b168b5cb7627f7b749739d5139ffd0f8604cf3bd1bde0d97441f8c44f4e59}
\pessHexLine{5290bda6ae91c78fcf0ff006b6e1e099ec0f90d2a8b30dba1e489479f1688d357dffbcf9e2575f1f671a751fa09e6b219b261c332e6253def5128d303ee49cafc7b15e6a54a68d3a614bfefaf3a7bbaea2a271ea97280d3ef78bd97e090f662057a1ff01a6e77d08171d15a63d9b92813a7ab0f73f3d183aeba4dda7b40d4674bb9fece81431f599db67bdbbe1d117eeffeee92b267ce14463d94267e497d5b1}
\pessHexLine{63b4bb08fc7078b8fbc92b366cf7e4bb905acb5f33e915b3fd79c594ae2b1e4cc276cd73d76c5acbbf78e1632f62a8c3532f10d4d36726e3d18e47af58cc4f66b11c6694bf6d17cbd4f8fee0678fa4a5a7078e794aa3ae44437f59817c4ef2333cec5ebcdca2d8c9dc505e5e0ff5dd65c7dc090f9ddf18d4fbc8885d6a13a79a94d1fc98f40434dffe9c6fda52f381d4306fe858b083721fd56e41882b1e4e49}
\pessHexLine{f3578d9022e2770361e5fe87061218d343bb5b888e75743ffcdbab57fff53bfce387cd1793a9f2877f7ff5bff15ff8effde5caff3379b93f0596706fefd80904343f94ba2caa58a84ce7a1b0d269e5652e9d934e5426775116c1056d5ce1736d8ad29aa0a231852ecb52069fc91f7e77364b73c5e86b66d1f0de8943c9f8e630a5cb0ba17d59e4c2d9ac3459ae62553b6f9c36bea86a2145287466542865a5eb}
\pessHexLine{ca2a9b291dad8fb9c30b69333c65d32be4309952595998ca67998d5617b296995718a88ab92c6b2f451d5456a852cb18f2e0a3cd6cb07559daa8329fcb6a78b2f7abe5f7c7d5c3025a633f616df2ac303e775ec7686a5749e3952982d559196d2d4b9d051384354ae6c19478ad328fa52c4b91d7b9556e78c25def8cc36cb98f2e9a4c04eb6ce532cbd1b08846079d97c216a6ce8aa85ce54b599779e633278d}
\pessHexLine{50997095caadb4f9f06cbba60f87d92c963f0b6515a20b41c44a95b6d4aa36169be743159d31d21b25942c4356d4061c138bac08b9920a4b524e9aed501b7c98d6eb3c2f82145e9759958b4c092ca7d47551d4458575b6d84929b2acd075b4063c2c317155fbda91af8399346d93ecbd9fb292555989d2060f362d758895c43e165a714175613349de2ca4107908b6b435184c06ec5fa8a4adad1d9e3205acdc}
\pessHexLine{c9376a2523443194a156469595cd43e94a0da6c8820c02d296db9861f50ba774a12a5787bc0ae0afd2555ce88b092f2ee76561fd613a510607012ea5cd422685290b55086bc11fcee4e02009418f982b964a686305686d1ec1322294d6bb7c6cba7410bd9fac00bb654263b7bcc0b7e9a2ac8cad8dc027195319e1f1af4296ca07696d21aa3a84121c5cc6a2344e66d9d86487a69487192338ced4da851a6a06}
\pessHexLine{1fa425a65451460881cd4d667c55692c2f544f5e1a05e556e4b510caeb3a7321afc766fcf4651d365f564b7f98d1c4b2ac85326053a935a45b29eb05a553d42e5828176fb0de193650411379571445599a1a42831995ee9bf14ff077f77364b112aa92b90fa1826a029f18a8a95840ad60dbaaa06d85e1caaad6b634c6062c6794067253818ba4efdd34b60f3d6a14179d75e0ba28a270990a98b51279562991}
\pessHexLine{434b1aedc01e7580c4f932c7ebab426b5d157819682028d0be495ae0e0a84fb252167980cec5562b702256df1521339583fa878443a6cba02a7c1a442073ca3aca7f9058c532aade0f4a61167e158fb40eb3056b2ae82f87cd8f816b5e3ba3a5c78c111f64b33c574a7aaf2bec559d4788b414559465c41ac300cac1d9de2fcdf1bb84823c052866283da87d5f14d6433b436bba52498882c4c8aa2e455d6853}
\pessHexLine{095f9b5239e7697275253b6c407ba643a6e9515b79d86c512a5d99da9719fe248cab8556ca85aace338857ad2b07fd2fa122bdc9f176b5a96a196a17a30eaa77be0bc1aaeaaca6b1848c40626b4e50795f082c54210a97e510b35a4193386f05d652c1d2567906c591ebda14be6fa6bf2f360bbbdc5de271548a1afa1eeb23a2c68b5bf0b8711021a8a34ae746d7b2881afa817ab886268322894530b0dcb6ae}
\pessHexLine{1cb87864b6a6ede8913f827226cb84ada354901949fe08dac7328b1067581d15542e848d1ebf4387904f2a7e65a52a288f8bd976fd19785ab7dd27e3b4e539e213a056cbd2c74aeb1032fec138e8420dfd2c73a7ad0606b24a056f82af6100542872682a8842ddc1fe5d1326f8ba9f51e6185714b62ac0650aa619539558415b0a8d0f8d024adee6c025e07f5b992287c5b130f899cb4ae7e2c827be314f6496}
\pessHexLine{33536333bcada0fd8fb27232e6007ad0cfc102190148c43ae23b152c8e2e9d941e56b014c141b9684805f4dda43953779ae3560a2c2044196a0970c8e5d25b59e71002e39d052c03c20b002db0a80afb0658e40a888602da7556c5acc846e66c8e7dd8fa79d1c2b5018255633a684f1f3df155883925c02ba02f6a1f65007c636621a4b0b9b9c506e42ad790951c106aeaa46d16aa21763910810280267b40dd}
\pessHexLine{e0f3722b2a0f8c007456035256f8571daab206d82e6a286e950718f65264f5d43979fcd2829d30385505fc284ae0717cb2866296d1d5f84c65b5cf558935c624d845080f80b4aaeb24a2010c055c3575da8f5bb33e7292844dcd8bc217062694f03964a272d845fe1bf84c5b918b80d98a2283e22bbd0f16ac246ad81248d9c8ac4d5bfaa688f330a380a414f8ca42e2c57d56037aa92207fef25cd00a702f0f}
\pessHexLine{d84f89af174a845c486ca4ae04de004b6427cdd824ec1e1c16e89f1060cb81c81c46cea191c04050eb013bec64e10dc03600144c998c5216a6a8339341df05076339b2a33fadcdd716c805ceaca50ab9837c476f2cd855e415e696aad2818c0ba6c6df38a8f81a780ada1d2b90bb3268e0b4f1a99afb2d8fec4aec8e4d34150cae811b284ad8debc02062b0b006d4b970bb603f8a6c6d714da7b5a68601d586d}
\pessHexLine{0b061a9e31ddbffc316c9f9f8ef2118a0cb02e82599d822902800fb0b6016361d1049c4100f602eb9dcb1c48093acf08e8dbdc10d514f508cbbc4bfdab9f1f5b2c0a04e400f242515519fc3960be428b6800a180c62a587ba5bc2f0dfccc5a00c8c17308945755c1e5ccc70483978abf37ee08694a80e41ac363daca0b4798ab435dd40e90178e50ed20840088305e0ee657faca5619dd96207d30991b992e75}
\pessHexLine{ca0a7ea7628f9b484318e07c54d094b0f8368bdcb26815a0a2c266d63ac7f69511c250c04d84cf001184a5a9a0d36b1587276570eaa85333d82015a8ad75e44e6958cc0afe550cb52fe07bc2144751892a5474617229a0ed60b572555947a91f9b2bb57c3b95f99c68d479590a2320d11efb686075a1ec320529cc9c37808a1ef04d56465ae079386a70b495867a05edb429d7e1c8a4e0b8b2cc737a22023a1b}
\pessHexLine{082d5a200203482d5d0e070fba976b2d325124a417ab022e692c0b32db9855decd78820300e06a9bcba0b14c16504ac26317305e1974b492d8cb5242d9969901ca86fb9929073fba201000fc8be5e8b27e5fae4cdb371216d8b6caa05f6a5118f004ec0124013003c218e1e6027f5450b1928abd8e55805d03e4360ec6d88d7d1f77ef04e83b5886cac26300a79ae86dd0104546280c76ac2c153854d4b91302}
\pessHexLine{8b5941d711e5409b1aacb0878e2fc7e66bd2fe4f5429f91aa8066ab2f205565401461630cbf0d1e16a40d6612fb080850f847852c00a2a0f45080fc08285c6988631c10fabaf47b980572201da00576c490907230293432e6501ad2a1490569549a7e1646b7ab698d9d590c60c70c1482927cc77c23050c502e206cf4597d63828ea424497830df1354ae73eca002c05d68c107fe872ada5831f9755c4e3b91e}
\pessHexLine{99ef10463b5954b8132aafcb0a7b0287491322cb1a8a2e67bc5200144b99b99cf0b286df51037804f8d285c8e08f021f8c2c2a6f8a783eae68091d5dd28ce7c0f60e9eb62824de1f525e38e05227219d44c5d2c37ae5065819e0064e5b09bc0aa1b163937da5f23e62c5dcd248284016004f784fde40c9d55955038f42dd00a3eb0ca02300df809be1a3013496d2086c20bc1037325b426b271b686c0965ed61}
\pessHexLine{307288b1c91d154a0cb01e600d05998436f5b186850498d10090a2864501d340cde6b0306313ba7df1cd916502a409083ec7f708e07e0fff01df09b458940eb02338132496aef07004141ccb42c18e5938f7b0f985acc6675cfb13b1873441e481920280282cad17b0803016755e020c6ba8707212ac049c2d01ab1b2444568b5c4b182c9387b1090965c2a954583aa2707e335f63318d3505a6f23938df552e}
\pessHexLine{024741f8f29261046010627c68b68cae64e482f8e11977778f9ba79639d44262cdb493b0bb787785bdd3111eaaf1b0774065a6f42e60d2cc0025c220e51252092f075a09ff9353263c5953aa95c0d8ae0094c9927d058a5730569574f0232b7c6b0d0faf80849415e7ab0305079eb136c59823f5916cc34b704f741b6c045cb32ae4b584cdf070340a085a94301fd82c05674e38e50a98465156507ec07235c0}
\pessHexLine{22204648219689739e0245404d081e7c26095b91c34dd3f07ca1ed22008800be71b051f04d033e5fc28c94be8c79415ecb0bf857753e366938728db570ed95f03aa79195b562a85564f03cf39a8e05d40cb021e09306b80bc06d309cf09081a932c2ff11c1f8f865b53ef3622aef05b80fc808d8da157919606183aa75ace1a6643598d34319595b8342c317f0b1b0b58732280a7ce9d884cfeba7e5f3e64473}
\pessHexLine{0b156d6db1421aaa1ac2a774424b70c74c45e30cef11d0050e854bd05cb85217001bd00f2af7ba1a3117a9cf683b2a8a5dc73219c240070385adc4344e83752ae56ae884cae90c9802beb7300c89c22dae00d1010a829a30d78948e81cbeb5868900be859307001aa1c1622ee06a1bac9927b6802b0ec50d34084f023e8f0698941580472e4634e9a735ace0b9db9483db1294018b10e357d01f7063e013314c}
\pessHexLine{09db049384b7601440d75214b1ae0115218b60341fc388d8ffdd2cd34540a7aa0da61d38d088d268e10b05e745f9aac8a0da84c0a82293391654024396d6c197d0f83ce0dfd296b2cef408864a91b793552d04d0190400ee28f0a0cdca5c99c2450bc3543b41c98742739092ac8a10fb9803f94afe1bfa07ffeb712ac894fb7b785a4e3d5eb32c189fc9aaccf84c66b2802356d7219dfa950598b1627046619f}
\pessHexLine{2d78a680d18060981c10dcdafea9de40ea3e7d5d1d673259e071a28bb98182816e92447f1040f8eb406690321578e802cba75d6e6097613fe0766ac9b0a0ec9fa9091d1c1904e039424d0024c159aa617a75d0ae86b1d34e075f6680f91e18bb2cea5c00b9790da3c43818804ea9abaa7fa2bf38f7fc84053c32a3012409161e2bf82c81a108c985ceb0555119ab0250217c7ae535bca4006f101a06b618a890}
\pessHexLine{2b6c2bdf3fd7ce536961166cbaaee17a4123390be88a6fd4253e2d038c803aac2d791d9849931dc0860c24669982a590222ffb674a4af228d1d807586a5dc0e330705404d6c6d21e6800064a9c809a8625ca01027d286404ae7606b63e843c874de89ee7ed3adde4d0aafa3cc47debbc2074879282735c82edb318213b60f91872983505575ad1de96c682e1f05dca392baae4b3643dbb75bc8fee34fe9a01c9}
\pessHexLine{61422d0db831e7190b10832c8982a098c1fb60020b830306055e13303b70c06ac06718d82a68d13ddbcf66fdda9ba794c3763886a869895509ad13e1da094bcd680ae39dcc318305c405eb49e82ca130adf4a17458bf3a02344028eade99cebe080ac2e39388b27225640d8f39f35291cb605880704b095983af6a2d5c9e181439130b0e5f16dac3f57fd19be7ed2ac6964b904182f380a502731036f3980858}
\pessHexLine{07bb547998adaa2c45c103e88c2913163ad1054659a1b4a061fabf67a7df4f1460556b4d93cf2f70b02e0a0e2b34ac2bb2bca8bcf60a088421811c9f10a20d1efa18dfaf7551825dfa981d93f1069ee32701250192d369f450043510b789358c63c6d829fe2e875b05ad1e23706a06d4051b09540b8fa382462a42ef2cfb6e1427df0475a4729e9dd5406b4012164b55542e2ba1776da5215539382313b18865}
\pessHexLine{0e788a6d831a93c406992b9c1e9aad1d8d56b05470778bc265a2846b9a63b715cfd678fb075423c408624c1e0b55299dd260166362a9e00b0151f64ef397f5223553397aa4055490d096e1d818a3ae84d3dae68a91bd1c930181970cec15aac0dea918c01a918f60b3e05699d199de7c09adf05e0243603b7c480a895a281fe07e05c5e0ca1a9a3b7335beb102bc0112ae0029796899d715dcd232eb0bd3b4a6}
\pessHexLine{3b39f98df0e3e11d425f60ec02eebec808a43278360e7f072ea85d801757c2b381cbe11dd1288c18808205f7cad1d94e1137410d7066aeea58c2d2961e682593f06a68826deea5cf8283d71a4c55029caa1a32cee354935960fdaa5fbaf6019ad6f1280fff035c87802f027e8307a5b982f85b3850598e2f0de0992061c84a2c6e5090c5129e4605b92fcad1994e981e8a14ae101091e4896ba1bd015ab3b424}
\pessHexLine{d1784050f8c2aad00abe1ad634e7291c54a32f80de3cfc445bf4cf76996ce42055013806f004c3e73e871c58781045cd403e6c099c3e9e2540098b9ab009deb53760d18a48b4ef6c0d737d786ea5a6003f8377a564f254ae1dc4952703c64a289050469f410b46c128301d612f4359569ea7fac266dac5de49f657fc9c2c5f9981aba158358601fecc73261541ad960e4e3adc6d095d014f021604483383d740}
\pessHexLine{afba14251c408064d12f621ddeade779920336aaa19a18549625d6098b5503037813b4ce537606fec3c103cea067b059d066397547d1cff1095f9c261fa8c0381134b9607c00ce1760980adc980a2e8a62d403c0131f0ab59c4365019d057a81baca0ad8e5fea97839d8a9d6f58590169a3baf0413c32a98281e110ab8c725a509f60990430827bc0a12de3df4b0ce85abc1b24af4ef57f24d4e793d2b4af871}
\pessHexLine{110c423e134019547fc2c016c040c2e18b8c9869606dd82ac9a356ab31aff201dfa7fa783de54a9d9d8b41bdc550c321773cfbae69f26cacf13d0eec51b894f6003f259341606c7c0fb09a83d0179ad959d20f4df5d1b59237c8c4f0bcad2b3dcf1ec084d140f9e496478c600378ce0270c2980a3e494df715ae35cf24838cc08d3deec1ef57abe612e456a28d82d18bd0b9f05821588c02407d035a5790e10a}
\pessHexLine{7c08d7115eabb4a535b990059c14efe040dbbcca6adda3dcff609691dd9d2fb3e82ca04290415696e74d0a8625780bf6032ac4c7c13ac274d65448c0d25085258f3ce1208b00248f1db6c3f37d607dce610999f861037c54ac559405035116a6c5192ad45cf3e8c104650169e14567120e8a03062ef11c7c0a2386a76a1df3abca15d870cd03440fb74711be00e541efe0732050361aa6ca49780f391d386026}
\pessHexLine{8b4dca182eaa7ae6d92589ecaf9a399e25ca0a4e37930f797a0f11633a5e3a1bc136d1c3898a474f0192e0a9934b9e55192844a361d4ac1c9ced72bf30b687c5008729872f0bc0e902dc68420545a58d2de0d1f1cc44d539e000ec570e3d2201da22f0bcb6d5e0747b937cea83873a67aa10bc7028c15ad958d415746ea05f09a35593f7689641016910190c9c2d7c66948ed02d3d8a637f511ee3dfed833d0b}
\pessHexLine{cb011da70c362313cc5c321553cd98d1604b510365333f0316dadb08ed0c71c3364383f0cc5a0ccfc5435296711d94872b01253cd186170a965f07c617ca9ca9c08e597bda4953030fe6903518b9aa62763210ab62dea51a9eed5025d8caec81030057cd82f50c508b720a8e3f2c72156057e0a56257b392070d501f0076c0f7b9a611aa92e3d2b37787dba9775d088e08b832795d02b053ccc06b324bc926b1}
\pessHexLine{8e5065c1411b6639adb1af783a92c50cde179432bc5820abb237336237df5bb36ee5641550f5799d2b05bb147584009a0ac05b2881396a2c6ccc5484ab02d18724f0741af430b2550d17a0a8ebe1a92ea44028a04e0399d350bdf01f99ab19187603a48735ad2d831155ed048cb6c6f0865b568548fdc398f8e074d0fefe724ad8e02ccfc1805025de3183bbf09087bc62582f422c5d058f9c694b758dd94b38}
\pessHexLine{53cc9f323c2206870d7f218fb72fa7acaada3395129618db689523aaf15a3b07171410045e358f0bc13002525341bae1a9c3d9089052788b7178cacb0352e09bd20176628682997510e222f00cbb0482727807304a6d031573ad4584928195075c1585b2a50923d335a0f814ed5b5542c15b1e200208e522a7875941b80ae7985de2a144b9b302fcef6ab8ddc2e5a560965ac80b60a6e1294fa1426644e98381}
\pessHexLine{00e406b8c68331615a4ba5e98e79ba89aa842dc53697c0e1527980c7aa8a261d1165d5f05c679950d0f4151c6860d43a659a6140156201f5013f0c92a1bdcc952e2a13a3cc23344b091f00da08bc541760af0973ed7a801e744b80af556705b42060228c11602f0f974b9b418f0190d5750e441b1de3fc3e000dc24df5a52c9dca0aa9d4841913a66c0195127ad944a13450b75665554721a5b5b98397a4618e}
\pessHexLine{2a6ac9da1556d6e04d0bc5261d4f86ad3370ec264c789abd6798ac0de66492822a8a3c180094a2cee006d7bac4329aac968a9a53c16383ee141a6850c0b5ca6b8d971d9db0bd9c80bc100138ef2eca90ceb2a2a3ce511090ba8e858a5965ea1a46234a2d4d8a14d6cc6810cc372bc69885a79427d848e26d997b84f10c335b8b1cfa066835b3a102a30092555841c008e693d44067ac0f89161e154c711dc7e7}
\pessHexLine{e31d9cfbbb105ba016e625c230302ee54d04e0046886e39e8a50e05bf99061e772034e851c40818355a158c1c64ad7453569d65330e18b48d89a05997b566530953c40564ae9782419e155d685c01646686c66d83ae90bf899f87882a6e1199f1ff793b62a7d6060e9f506e8b0520a0b2b1f01331cf8139fc4ac12b8ac3cad0d11cb01ac16c0b10e0c1c801dab61b50d0f6119dead562d85c6b35e78a30292c7}
\pessHexLine{712b51f0f0d0d2bf521573f40ba65881479d84379ef1685499dcd00ad7707e86a74bbeead10307e481475579f01b613c5002a0133e44a98265278a151398436846e4339e8942832a9b31bd478a62c25c273c6a3423ce5ed4d6033df81cc82f30c99f718c5840b1c0a783a3c71a1265a0659c03e0c13667e020f04b3561bed353e64a963c3e87a6613a7204f4c3ec858c2602a52ba8b768a4359986c68cf87cab}
\pessHexLine{8b42c0a55419cfbcb41d990f76e8d417cfa236015c5902666a6c1953b86b2180bd8ae8a10e20814555e01399e9c6349a1cb62a30c75632e17670badd69da09a090b078811192cc32cd513b8d6f8347001712b0cd53c166d8526773883e8453337980e7d1a5d57144f8feb148fd675ae75b253415cbf7044044c09f6284d0e3cbb21c5f065d52d90ade720de7bf36c269b894985d32ef02fe67c87b1ccba65e9d}
\pessHexLine{b7f4b6606e0559035f88a883c8bd8095c80b03370fdf097b076ecd4a23e1e44aeda969ca98e7115290a9c2400aeaa199d2c1ebc9b9397c0451648cde41495534446088e8e1a9604218e082212e030fa824aee5a2c37a9043196f907d12f767b0e391333cb3c1e062199e0619e5214d359461595014988f07738a092d236a300f39bc13070994a5b50c06f74f9102bbc19f96da303106b804ec069b03c73ccb0d}
\pessHexLine{dcfdda6395147c4a65c178f86f215d4e967025543683bc458adee5fdb375d4d0c16ec25366f94e510728676f78885d9704309629f93cde8a8c88d198fb3a738ac205bd02449d9bfeb9e8d79dc691850f583d80ca74b00397a0d4023e23fcfeba88b09b3c82d4601cd85a300dd48c098c37c01ac400fdd13f55a7d79a95b9948687f1808f92690cb98c395010808981f4c4aca6dfaea134bc339804de570e640d}
\pessHexLine{8300b59af54cd7dc1c7e92d450f30c0b8c249d742c18a21a818f81b5cb65019983bbc0644616b8c93237aac09a8a1a02019963e27fcf443bb8fcfae169b988fba62747c715a099ab16ac87e72ae0071402bcec4b5f65d08da5848093590d8fb2ebc2d37cd7ccb784335dba7c78ce1f21cd476e043287afa34a9f66f1b552d896826815db091d55479b8383320563c6421182cf08cf5940c300cb0e4f75686f7e}
\pessHexLine{34323cca04aec1ff833775842181baf0607b9695097a0b3a63fe679022d79a877a4546c3ca232cd357ba7098af5d80a881e8229e294d9e33d72d07a341adab9aa565962968d013582d2812e04808396c9a2db0a13913d46b3d36157008fbdc1c04007cc6921e1ee7025de832b05e4dd61ef84097005500235100d095b5013bc15f864f822d6612a9acfa4ee30f79a78bf579fd17d06bd4c08c525b6cbd21dba9}
\pessHexLine{32cf5c0ecfc0a85866f011e12433f987191511fe1613d74a402308fdd8846f1ffd13dbb1b72ab883a103079891e58e2527d0c574826da5816ae14352e2e164f2ac3ef77893ba6055118017ac900b7164bee6e0bc855de1a3c143848280625774c30b187dc8398f604d84e986dce54ca98039abc19c9ac72a35c492d87e6cb60e55a901d281d65405355901d5199863b8a15062603e07ed5bd05b805674f0d9f1}
\pessHexLine{360c18303bb50266ae4718f3e74558b67c1dd82f78f24ef0d452f138112c002eac60d180af00368051e11eb08e2fd4900938413a3a019718fa140a7c78b2df3f9b564e0f7036530014cf3b200f9ea56e95825dabf0054c7587dacf59900983293359818945cd7f42e168f820c3739d272dc15e31a4c66c0d7c5428b202288fa70c3ce4f58209ccf4f2f04e2cf6cad3d95e5d9796a177c0c9303cdb1f1f9fda3e}
\pessHexLine{31ac31cbf0f0284b2b220089866cc366c2e7e52108762c97255c3b708ad670d483d7466ac03242303736d736ac7f33cb56e059f27cdcc9028ea78c8c8429e68116066ebecf98b0846d4cd5fdb018585b5809910a78a03ae1a516c3f3fd62d6bf86f3a407c8afa879a081ed830229028c8127fe17a682a9832c4b604a0dfb546655418f2e57658019d4b2f4c6576353b692930147e0f6496fe9b3c1cf67aa3954}
\pessHexLine{146b701c0b16230f486d41ad4d8ca744a954cec4c2dcd5700b460cdd2e6a7a9211633c9424bc230737b48643c80aea3a0738b0c6f882b525b60466509964f11014749d653cdd296130a40de5f08c17c7f83c970f19b06ee4995500f422feb61a2009785f64e07de0599539661116353c1b58baca05c6a7e1b28e6894f7ab754b57fa0c28bf824634d059a6521632e02dd04906008c0585bd018cd55035b10403}
\pessHexLine{4367db94b108008d37abed84b9ce03440089c090d8c082b5d2f4494505bfa302fa8197c33a875461caaac142d9a2ce6d2a644ba9e830772333aec393599fa2943a874fe16d06f62eac8f35343660a304faf3e0a2001d02296451a48797903334ce584e9915f85ef08d189b31b5943e3afa704f7366f0d5355c37d806e01ed8cd3c53da614523536843010fd9e80c280e3a01e2623d66f605736626cdd611a3ad}
\pessHexLine{313a2c5daae3773c0c577985d52da8b4f14e60db182a781f6012cc0f8c18609be85ac246c1540e4fcbb0946d9776a5001074932d145884aaccc2912bf09500b3398d818af8bc32f5ba80c7601c93bb80dd63058f273363d335d1939302566073c1a348881d8f0ea4a0dd8b90f8b47890712b986c5bd5250bb9628a73661e1a062e93124a4f9bf224d2008555307db7600e88671d542cc020406300dbf01c58fe}
\pessHexLine{00a7a02860fa0c9419d07ba016120a7e321c89b129cf0f6672c64233a03c0dd313f15d4e43e46509689dd02eac9081d8331bba2a15d3ac000b353c4ed83068a67a6cbe4d4b6307038755969074168d4bf25e096f92ad42a04999c70aeb0bfcecb1ceced7ba861e8f555ed2bb95bd892087b920f2e1cdaa95db65a18f33ec15d487621016e2cc6e24069833836a037ad1b5d400448cd816308211409bf5208402}
\pessHexLine{90d1f1f9da476a0abcad003c3dcfb2e00f57e96c1ebc08f0152b36b648a7fe9017180ab8e8ca2a7c55e95c993b1bd4885e6be79f142c79c50c39f4a8074e823182db0a560f353c622665f0a4bc2cca5ac23ab24e5f0388b2014c6416801e9de96415356bc3a1d098765148009290153cb0cb2ccf42aa9cafa2e17a05ab5c64d5b594a5ca1473608c28ed08479ef7ef61128d074738284f1889c86342eb646e60}
\pessHexLine{e315f8a4828801db96d4984ab100177833354f8130ba628447f60936c7a564e54d001eaa20432c6404f8126c515181db015078a8c432664825945180147a46f4e0a5d059532320e263601fca56f6738e8f620663043c001402f80126039b40335ae64956c6e13380ea6b963715100f38b75e1700be79958d4db66b83d1029ca9a6bf528ab535a166cf0426bc64706901628a029342ca73a8b40a1e6ea6b1b21e}
\pessHexLine{1fea69964be9c6e66b1f6701be06560f45078f1f9b9147a324f058011806d79f68104ea6ab6015f20ae8450281890a5c09a7167f1adbb7e5a275fe42d80c9465545e664642ef178a3a5f330946cbac2a6d069f9c88cd001705989bc0363d123fc7e0ddd8a63d6119d766796209a00dea28b4844a720a685333e70a8ad1e908b457433b423f813f554a5b63b436c3f20699da4059e1a74d7962096aa61d7225e1}
\pessHexLine{0b69c121a1a485c1900acb5a01f9b141599ec954861402963175d56115277cb29148476a197b321ff45fa16a11617492d70573ee4a09159c33b688d1a128b177e049017984ea2f425163dbe11ae5d0d06a74be56827966185860e4a900bf13b65400b0392371dec361cd617dd8ada08a4c83ac59ece0b3e45660313333a6539e9f9edae9ecc05935ec8dd2f04a3251002d0b002fec57c56fac4a380c90809c39}
\pessHexLine{61ccff29b1aac2e534a9a0adf3113b90e2b2ed6033db89892a638e4a09172cd425be22d61075490d5db892e61dde560eb0070934116ba001a65c6e643e3659eb0ccbeabc90309c52f124096e87cc4b93221e3c122cb9c295600989670cc739805d893fe24d588936e6e47d5ab85f434b0438a4828586cd2a1dab662b08ba66030d1b986a0b75486ce4b42e98a9af059658c04c4868f33c57232e090f3c4f24ce}
\pessHexLine{9ae818311446042ac1aa64ed37c4ba841e16d82a9d792388e4e9c27ba81ec83c8cbd0916ae4b6f082781f5e0bb838bd18337a093a0b8c0d28572994c8d5160d13cbc6738aab09ed8d4c814992832bc0823e365cd92d728c20be67cbb5eb72c03c3f119fbf878cd8c0e164e55541d10873c87065360d81ae0b352b9623baa543007f82758f70450363231af3a3f76966ca789c78225ad2cd40ef0f922d892ce89}
\pessHexLine{8357c6f412782ef0d4d86f43634e204f57b25a41d4149dbefce69359cf0f97a137235c4d4057053dedb0b52c60f12576b4b4118620e07b332d03cc47d0acbaab24fb463878a1009ec5c894eb87b3ee3ecc81c4f3cc3548db06f3cafe30a5ce01f5a07eaa2c4416c433f35041a9e9d4044643070908d6f06c67f10813e020034532826b65c6843496f4026d86ba2834c3d4301670fe8abc0e3a632687aa14102f}
\pessHexLine{b84dcabed628fbc9763d274e8daec9aa0ae880dea5c48e09b0a062a58987ea1265e558c703d8ee802eeb801981a5632c39351087ed6bae719892d39c86950a1e98b3019a82b707716424153252c84287b24a470145064631350456122b0100d416d09425dd424f98f0e2189b9962c0248e46bf7609e43184ea8b4c321a898f827f571bcd162645884ce284df0263661431b8983067cae36df52d82af1e60cc59}
\pessHexLine{0fe973f00e602fd7b38066c30228a0b8da8ad49b13d002984a1506b28b05c9a0f8e28834b65a80261169415f0f402bd8672344969e38134a38b932483824c083961dc664e658f2ab64c50a7f03d0610aaa016b5e36ed09c6f7e9e81a12c85c68f0481e99b503d85ff11009b2af2518ac84fac9a0172050349faeac79cc0f986a274ffd6175d6f1ae94f009d933842d398162b061965d3553990c4fe018a30000}
\pessHexLine{f021e4a9939aa9d81d2b42762c54e6f4b53e510c251b7e815f614760609c89be888c1f1a1854c055008f12ae378419acc6365c257056c84aada116a5ee3d6a39ccfa25acf7ebdc6e4aa7a1d9817a01b8a3d4cc60d30158c748ac32ac0df34ba09b64e10c78ad72507c2c82cc0be22fd99719753ee9796918968a69e83e454d62aee14a6bad458e3d64425bcd525ce132aa5f519400d10c38c36dcd993f25c3b4}
\pessHexLine{49779dce8fac0c18e2997e290cde9e3d87d8888ba7e905943debb52ad836c144b03a83fa33d0c74c7706be4d4d95a6cdfa09cc748c616a038403472d94ecfe57d4b9aa4a4907140a22f3394fd7f02af0c11d83334640a84ae68496b046850f237ae227a825df0e9c48cd3e823098f07c79100f339cdb08c730ab8d61299ea9cb2c33363aa85c60e4587b5801561147e611f9e1e9de2e3e87c7cdf6a4056bd035}
\pessHexLine{3814db294b290bf61781cf13e89cc27315f0c4739e2d315f3cc3464b0dae2e818f007e015ff231907019df2b0a96bbb17e2ce6f03b60234555600b331e30b187187dbca88be0f2acb46c4664b33ac8cc02cdb00be2f07ccd1d0dbf3c1fb314cb9cbab64ca79e607e2d04151f78d05bd81727594f93d3cd019415c11419bea9546c9319d90c6bc49afdbc5a7f356bbfbf06fb540b69c3a459878582c2659124fb}
\pessHexLine{c319768acb4d845fccb8104d82c6ff794654e16feb821da6a041aabe0e4e67539f3ab1c1c2c3724152eb38e8b2a2027e80fc431c1c740ca0ac32cc5581a008c973b0ca899a1d9145d0eca5363ce51f7d688906205c2a4e06eeb739fbe2690bdd9d41d1d4acb828757019769169eb45e6808934be551227e4ec2639221abc38edcc94a5f25a76c4b43c547529ff0a40121e83003f31ed823abe4ce7ccd67b26b0}
\pessHexLine{80692c0498c5afbdbe647bc273f40517802d5a0d2c6819b3c876c515b049c5a0072b386d5ee4b90502c3eb4816acc28a12893aa8fe4ae41366e4fdb08be60af556ef03b6348484b0bdad647b0e287559b1a0dd02d5b93a8b6c38682ab63c000083f62d99220d255800c44cf9d00b40a45da9f2bc62da7c846f9c09386401a2992a987dee89e2d93758429ad86d57615de13b316793053a2318ba396bdbf5ca6c}
\pessHexLine{75cc900c32029a6840842a57a9f5325c3ee63fc00f0176a0b896104d66cb28a332c78641ec6107c35e4e99f3dd6af56b0bdc026e95e023766fd16449cb8e7eb0972252c3e430c756c37bc1a6facc6665802664f10913520ce0bb9d32e5695b10a54b70adf4d187544acf1ea7c6a912a692204708c500177b5749d6c447a9004d6a68da9c59187ed28c273004325e0be5a0a259ec9cb3819c81ead1b0c64ac3d1}
\pessHexLine{aee070638d6306fbc80e672e2f415d430903b33837c2b4bb04b5330f2ccb816b1995d075e6830587f80034c2426a1844c7aed4809886d5682a955bd1b3673645ae72f6fd9e32e7a9617630481a0a06a6ab6638ac304c9d34ec800280132c564f1444d1798d0fc4f402ae5a9999e0c0cf951d7133fffcfc10d62da7d6e7f055319f3682c5670e582b937584e0b191bf92e92498956a39363763cab66158b9b0d8}
\pessHexLine{7230eb88d56ab2a0cee10e037159c9a3227c4ace14435bb07a11a003a691f92e05db6a0344e70007cc3de139add55505eeee6d0ad439e7eefaeba394c0b10a05f9bece5929c6e3da9aa51732965046b228a429e046c04928a991ab006c9b2b2c0edc7a55882953bf6bf7ae4bf8450369d1410088862e0347c22e1712d055a6b67211bf328d864d5e186616e0645892bac8623d65c28b4381da64394b01d9a0a6}
\pessHexLine{8267c69e366cbea6b29c753eac38071c003f414a6559b17b02347dc9223888c988ad4c4a6087ef5aadd6f80122063846aca929330535ee55849a31199bf15a09c55b0339d62c4b01960461c8bcaf2b863546a6643fb9d3709784375b4089c18f2f54c18a0568db0aebebd934d200257868082c620dfd06574226139e0a4b5d3566a2df3f5b808fb3b68ea552c06bb963970f7ca3679e602e6aef98b114a8847c}
\pessHexLine{ac5591b371400523c62478384010271d851d51e917562b42ad1ab86e39708eb606df9141346ba831591a26bec06a9790c78abe76c4a4aceca981cb6a5850578f28d70bbf120aa5aa79f4452bc19a242a588607942973a857d888e8ea822584a92b18103afb6194a5625bb0ba1e9beef9117c7a16facd558030671500648d4de3f1a6ac2ca08dcef01f21a3df152b9fe3bd24e3071008e7d8369bb7248c02d8fd}
\pessHexLine{9c27ba5594ec5f22180ad45955f2005c34e53585a925cc13d0158c56601f699783953cfbba3246950390d5230199e648a915a78c421bc9784e96f92a0a202bc9f63c700532c5269c5e64aeaead84abec9da18a01fa62d044038665c508dcd95d68d4ba16a564730c38ab5560890b768ecdbf594bc45cc1802556a2663245c98a41708fe28d1f22c7faab624404cff64e57355b7c3132463917acdb6743ab2a9d}
\pessHexLine{d85aecaa2f61c460384d4c0cc3720d2b34701180f5981e65d87e17c13b89bb00496896536a08353e17869785b2952d05d40adb6567aab0c494b0fb3267860eb42e18272b0cddea6a7c56fff6b7d5f2acee1978308f9553057007bc369e89c0ded725d34819188552d1cc63c8612e03685ca8f8b105bbd66069274cfaae95252cc11e81f142e830ec9ea74661470b9f2ed38912608a110136e863c162915bf63a}
\pessHexLine{0d5ae08381e2e584e91a6875b489802f80bb0035f08ad9fcb34a4229721a2a2b552e60aa2084f09721186cc206171dea1b8f65d2463361c60bf556871a88ca4234d217960eecc9cb060021339862acae656a6660e3b2c8c62bca8b804f8403cf5c28f182397f6917cd4ba5a0d820908ac78559c9b319b6a0b0506bf0da75a10576bbe629292f0c32e05ea8f322b28d35f4847ec1bce7d043784619f22c8b8019}
\pessHexLine{b056ace5cd00c8852dea20bccbea682be0565ff13e00564618b87bd1c19717555d6513a63e2bfb090a5a9b316fa6a5b198b0643640280cfe133e16bc1f36e44d2debab183d501f3c20e619c270c1531fdbd874e0756a24592d05e6856967d83c10ee144c6b053f8bc84b2332a50d54010bac32f67410b52c5941e6adaabc1e9b71d73fc2b760073691771e646584ba11bc4da40cec6202e7b170ecfdca642e96}
\pessHexLine{2eca1cce9160f542e6335678c1499213e6fb8f963e077281db0a8bc7e67ff498d9058147b251e4de0b38b402bbe704aca7b3b52bf3d49014e25c28b6a51bd13fbdf71731359bad16ea926d00a4c517c04b15d078ba72584576da0190f6b4a0801d78075e6b845567e12154f2f0b4a7b5938ef557b0b78a117ad63740f62330b061e20f0b2278e78f13be86f500d0801f200a95031945212a98ceeeb958f6d391}
\pessHexLine{288d2dd2f0d0e0097b5f2907716349538cb90d8cf140e3e00bb1ae9e796b008e5ef086091ed9eb52f5755ee45cbbbd6b059363ac22fc4000d24a674c724ff12a66ec5b59ba0c3eb8cd03f108364a95a6c8197c65f685806ba5b3bea9be3622d79593ca76bc82bd31bc2e3245d663496484b532a5312ca86753ba4875abd93f167bcb3664b09145c64ce69e292fce7b2cafeec23b32572935115195e6ae58ba71}
\pessHexLine{bccfc01a5e195119657278cb6c606d589dc9d3e15a99be699e82d976286ec68654c9aa0e1b9945a8617bb58788d5b01395cc61fd8c2d3c4b81325fc06a416f5616deacf0cc29e9f12d1a0fe6723655e1f94024ca8b830a0b5ec0e69b9ce75791f6d1c2fcc278659ef734646cb8c31baeea324a9ee4f578fc4d9ed1f98d56501bec7568797b0153062df00a1b54162119009de90aa8b02c0b7e18fc42ae2bdb9b}
\pessHexLine{850caabab043537524832aac938e95164614bc0f09cc015d6de129427519cb36c64c309726c2b96103122c2190a464d651e86b57d9ccd6bedf032aa02833f82d1abb54b0a5725930a79e795325fb9e41af0866c062e95850ef1c8bc854a904c3e7311b9ae743bbfa8717c7558ed5acb5b055519780eab6d00c94404dc0aec03b2a9922a32a01e976f0da22b3fef08f1caa6a70a7ce802e706d95ae8d8316641d}
\pessHexLine{8a16255c7820a25430c8aa18a617d42935256363a4ba6699918b9071adfb826b1f179f1fe1f9a54e0097fb15e0f2d15fd0bc80a4c05e54b49f190c27500b9ca7105224aae2dd21588a22c2c6fa82370165a9e5d5f89ca705adb9ad1cb018962df00ac5ba82386183b0c0bc6b0cae031c5f827b6f60ca0c237dcae759cca1296bdfd74d385dffb4bf96f2b89a0a608b1950358c450ee185a300c74838b82770a1}
\pessHexLine{819054642f9c327395a64ed4d14034a005a076fa6e2d4a6ed7ebed363c3cb582ce3cc4ab81e518de00c6d0a2ce4395ae636022412e19f85696371761e7807d8288355b4339c532b57a60aaaeac720036f80150c2105c273034a40d2a560bb00e7317d82818dc5eaa32797bb2cc5202bd626b465ef2d6331d0dcbfb3556b1d53f159ac230b8e9eb4256d0ae353b7105e67db11163a818d2e6bd7891399a42b120}
\pessHexLine{9f27a3b061cc0a6815043cfbc576d7e9f6e169f57872efa5524c6115159bd3d71698198812c00d5eba638b54a87d083376099b14ad29f125585308bc563c163d76366b0a6d9845f43f7f5cacb75fbc695993748104965e786599020bfdc776fc5012003ab586963419bc0d2c1a4bed01e0eb5c32178d05bad53185bb638ed7cbcfab9454733cc16256204c5f0610ac893c991219d8199c1554d0ec902dcdaa89}
\pessHexLine{b282d705ffdbe6ec160104a41997130393fdb868c92ec09e60164ee644c96455cb8035c035d47859619698fa1656bc4585d755c0c18377452f073e6eabc95dd734a736043b2a527228fb4ec02116c02d4e12c4e09398c929a34e658b00542ed7d1a65e50504b560a161e0fcc948a04db4dc061cc01b5850905abae7c60208f09c5919103e0b48ae79a99c4b4e0160d7cc88bf1d88d1f28383b5647754cf507b3}
\pessHexLine{f9d28ad566a956222f4ada08402453809f01f7c067cc6fb310188870e0519c6333694855c1561e805cada842c73c7fe489ed633b82c10abfca4bec3674aa62e040eac013c500446d3d009a147995b17164c6ec710764c63a493893de98217ee05dd0eddc820021ac61b078a51dc01fd093e3cd253cf58b5230cc54c4084f9070ca425623fb112a417f177a5e0dccf4216c21b56d3d94d7aa64a0c2b0ef14b62d}
\pessHexLine{f0ec19c0b7e6e568024845a522748997d29e9d6b0cfba73a2eaa7730c803939d349eab920ac878c586a069d270ba5836c4d417a799602b2c9c4fd677f15e9d9237b4015d45afebe05a5dbe3be6f9d40edf636b196f71d2e3234ab05bc56e04ecdc873780ef9e1bcd38093d5bcb087eb40eea3b2fa01ccbca9aa1c54bcab5d5ca11636bde7520601ae0213b2f0061330c2ee0c7430bf07e0248916547a9c8ac14}
\pessHexLine{e28b4ab2257dd5f94187cba5c263cb6d850ab0344270097899b0c95846c1fbb798b78cbf879395f1eadd1c92cb7c571a6556350ba85636741c9be847c6225bc1b35840e6036bc0795515d44ce04112d49080b953dc1c09379355bfc25b2669c7c842d93cd3a9226a6cba064d6f5a990958485ed00ccd5339c922188337af6bac20712743f0a5af2d016295470347d2e76c6bae79596b2986e65ba41cfa769ca3}
\pessHexLine{000308f629f57016a5ad9887c4ee6c9025b00c3bb1979001652b36c9310ce9f23626b02743b175560ecc7626c516064e0660760f83a120c5919d5380b9c0381ad03213d0b9968d4779b39bb2f09f6dc9ab132496a294ba73a6fdd571afddc93dd081d7e57a530b3658665972600765c536e2709963c142b89c97f399941e04b1d50eaf5548e6a467360ccef566b176cfad4bb5790b32dc5f6a08de0c6924ad9e}
\pessHexLine{7259845d04be2e3cb85c05ab59071804f4395c3a788fd01f4c452acbc1c94e603b7010aff7e2ad4a858493c8b6f12c7bb3f888c8ae831a98d65459e00d6a6c0307900dd90b26e74d9aa66ba6c482f41fb78b133568e0643860f21278afe4d1b3649f41ded066013ae9a8065efb49f9c20763f50147251c08ba2f5ad75dc6f1c87de707f0119aaf0cf047ebd483bd84675583458062217050256c60643cf3e400}
\pessHexLine{ca22cfccd9bdc944168d1532f383935d14ecb3b0019be13c6f208777c57a11c3568874fd057ecd603eb18d561715cf8c249b0616cc3ce0b5e4410dced65c389258ffa8ea7346f0f31860e801f578702a159cd42c93f07d0bec9ae2dd06f0bf042d4e01900b25e61408611ca41c9cf03420c48e3a32b55c92051d38cd23b48c564b6658c5bae4d1bf634f78c1b411286756dd55b06da5001acd3ba6daf5907c63}
\pessHexLine{1e7dba38e2acfe94fde48a94801fa01e816d24e158c1c6449a0098150ebe602b6678b2196348f013600b0c4bb795ce26cc7819d660b54a6a93c446ef14ae04a494e4cd93607c0129603816660d568ddd2b6daa9a743c1bcb8e35a103735e1453f12e74785aa24a5727b2e33b7ba82a286a613c63d2f0e7786ce37357c06b019004b064cd1f649c6932fd732611fcd92c8e36bbe4a537063631afd9ac4eb00a07}
\pessHexLine{42af5959453b0edf2bc80a261606dde013a151981fc3adc7dcc796683d73b5cbed080215fc70bc3b8f9f4bb8585084cccce0518d82d70e2d264d015462257b7f0b57b3284264f0674c3eb07dfca29353600f8f94097d05240e06ae5639964df06ac11c1a5f5482659f6c8414d932368384b06337d8a98056d6b51f9eeaa26e18704a62ed2d53d9d846c4b1f387e695e08036745f0974220b6925bc63b6ae0121}
\pessHexLine{10b9e54d567a64b68fe19fcfa18d868d0d29a916ce8456c9b993c600cea98c7537b5d04649f6afc4df4a5eae66a14da32901204b8019550e4c979a16b7f70cea01fe35ef66e6418f958a571682072154a557bc655854f0f50aa6ff6ac57304962487429665ea3c3c36d769f74807d4c1a452fc5b37472095ae1d630c99afd9acdb096972de1d0feb005a515619db7108d665ea015e3c5c56cfbebb2da0e052bb}
\pessHexLine{c33c23ba86d6af652e85f582f76ab2ad2a18df62fd3cdc34000340a0bce6090103616c211fdc84199f4fab7f4a5e77180d3b3383f1e8c958a6d57958577c20ed34efc2835b05afad4c6c0c26f692e7220564b41e9ff114c1fa743747e4c97fcd363f39eb8cb05830d2b07f85a9d8a925236070c41385cbf1a9f6ffb0f6a65d921dc791f64f42eccb471204353a224710c019cd996fb112a5d3e8c234ba45f2fd}
\pessHexLine{f5af3db77ac9ccaacc2c00d4428900d87ef3de0877b30877331177c114ed927c3f1e124d27128b43fc0f43cb664535918d45a6d888b3d9225283489f9e2029394e2519d43245190b3a160ddd23773fde85dc6fe2567c20e2bf26c5cea1ff246e4a6f2d5aef79a197af32c09155e4e05bbfdc3377ab2d58c3fd78cf441eb0409a46d4131be2413d4f3db958145b2b5f01ea5696a97cb42e10252e19e2c0ec768a}
\pessHexLine{85d8f88a9074ef9c8d44231d76885163a1db521d658badd72cfeae2fa5af18f96d5869187ac4224edefaada169790b4ebc22a250c4295617d52dc632e92d8425066a2bb363fa83572c015b28fdbb5e9dd9b40a8823e8ffd98ee90754dffca8f7233eabb44dbbd023721d63c490581934602d831483d08a321e32818d42655331b8b68ae063cb52868f73de0f79d90ee5506d9a98c90ce367e243e23d5754a732}
\pessHexLine{dde1aae55c7d02e09500994bc958792aa90a2e9962ae473ca67dce552ba3b6bc52335aa719df220616a940390b606a9364ed86258091cc101f677cc5094db74913a65ec8f5587f6aeffe7a78229f5c666f65ec92a76a8fb0b8f05e74c7815ca87409a0a7817989f75a2b19d19ea484377a5239516eef35df0976e6e150f5fa7b5d4c17299b4e0c72b5d50bbeba7461d4a8dd6f2b7a2090391189c6c12d23b031}
\pessHexLine{becc484e433dc346aa4068ef304733995ade4c6d0a03e1b8a5122060984615737622d2cd47ec1ca650a38a96c063db3736df27d1ed337884584c52d6c71f85ebea10681bf3e23cce6f87e4a11747c6d3971143659c3102fa4e429c5955eac6ce3b70fbb9eaa10a7755ce5a4259b477894e06bdb9d60f0718b7c371d04efbb113e90ce29d859e2ee5364405a66dd78311e7a3baf78962851f296bd9777fcc9dd5}
\pessHexLine{41f396aaeb4c5aa242d30cb93a31643c53e818d42b8858e0646d81760b2311ed4ce06ee9cfe11806d99fa03f5fb9398c60266a6b18e5322c25225e589b7d46471734bc5fa9b4e2e67b23147aad3f1fd740a7eafd22891b51b95e325315c24625a0377f74d0584e92b3dbfa9baa534260227a6434b4380d02edaf0b7771c4cb61ba8a9e7391335713829e0265c09893838ad570f477180e20b25eb64818eeafaa}
\pessHexLine{c84ad5d197d705bd6cafd40fcbc24571226fbb45bfb426f7c6b05a9b20311c3d9140ec828b9859f4e366beabb02b91418d5e17f59bb734079f0eb98bb642517d025fa781a9036dde2babda2b8bf7151b145ef8300a5e452edb62512561f1ece5e36be35ea80dbb21ca20082b3eb6776a5bef2e27940c379688c531eb4e673442a461e26d6bf55d7bb1c23e0841be2eec45033d2bd6b939079a955b8857694b99}
\pessHexLine{1251442b5e2ff48867b70a73d296a521672102196873470b7dbf2ee83398a13c93fce40c70d37d908423cce6504eec4cb00df195264a6105c6b79f2d6d8b698e5859c7c8ceced785a5adfd648890d61fb45dbc0d78bf6f84f094e006606da8ae0b338978d09f63f45a7a305ba0529051b8d994f1ba90cf723a7755e6703fa3edd0913c1147517e504edf19f68b3699e8157a334a097829e480b1a1dd7e99d785}
\pessHexLine{fdcb7af7e3d90b5e8ba1617dd35195986869e97d0b870bf2085de5009553fa2f8d71d1164468f468caf4f87db7605eb986fff2ee54f25c950b2ad6d10eb56853b681ae7aec5a3dc25ce6b89351094652b224ec4b18a0b21d555d7cd45e1bf3f4b43c08146ae3216790b88766b419013e4871e3bd669ff452ed018dd1931b733abcd9cd40f0e706243fdc8818aef972f25a867581d3687c1aca0a882c8da86239}
\pessHexLine{c4a1507dc15809b25a547f663379a24b98382c15edda77629d412aa141abe5d2a2fee826065f39a2c4ff0fcf207d5006de9411b199418daf096fe97f6a515eb2b419dc88c57df8530bfdc99d43a8c2f2a56ac5c7e962132b0caaf11d3354bb42a6504ffd968e108cc38dc843e20c86c5fb56b97c8a76ee3480e696b82d4e4dc22efa2d910028799089820f9c88a00ec3fc7df64a422b0a04305ed8b4acfd9d68}
\pessHexLine{cf6b66dba22fce556745dd39c81398f1a52ab200b2c35c87536b6f0f075a4b65dba2516114c5b6fae7ef053c818c256bed4dbab504d39c1548d41274d92295a74d8e330a0523196be891e21c4d6f9d5ea9ad4f5e6ffc367a1d2fcab2686f700e994d7aff7d4c02bd1bda101a522f8c5a44baadbc43d3299a36705710b351de6d5ab0d783692dfefc1e63d6d3dfa64ca8c2a3f725524467932b0832141a363286}
\pessHexLine{b996c9e7e2f9f98366446ef3020b6439a5eef4126fbaeccbe002de8cae8a5f5504f4e42b0630f144e3d28a8275840119332a0577c7c296e65c98869a742bc493a1ed69cfb11be25c1e7b9098b6172f3a1456cc81aa6b7603ab1d54d45389e268915bc334ebe1cf26fab6dbbd585a871fde9c74c69551a17678526e338609b401b89e55bbf3cccc383b718b15c5dbda144165a0aded994506f516e7f57067dde2}
\pessHexLine{4279fc8889f08f68390801f90f55ee9ee2ea206284a683a0dad35ca9701b2a8a60d2de6db91ee6696cebe412056aac8aec9950d0e3daa3aa6014ddb7498250233ee980093ad5042057352f3e21b21ce28d409fd0c2f9614803330bec359e17dc2768641186cfe8b13ad3b9551bc97293ae958a854937a85e3a549f6ebdbf4ff1cef6b135d6696965c6f74c4d0cd5f522fc804d1c0e7d51087150cf2d47b9aaa9}
\pessHexLine{8dbb4d7160b40e5e3c3a7ed9764585ab02fc1031562a5f1515151567241642c77d514894119e63deb688504c9cb4ab0f180c98722fd05955d14a56ed8a4f9a8cc50515c31547884efcb6e1582f9e34144339a2d6700c1c44067c7acf282cdc0846988bece477d99d5e34ed62bc7f5031c8c29128c4141c3ab420f5b34564d001d8822a31fbad442ff6e0f28b575f1ff5c5cf0e0133995c99b5a0565db316bfeb}
\pessHexLine{4b64b39a8037619c2b09d3310aea8e0397ed191c54896e891e7c7b3bcc931ecf3f4e453b93b68bd88841ab7fe021838027763ba83100cebb5246a8745eef82df44e847ff622efa92b7a37df3560ce8f4704cd47f0dd52dc35d0cb32b5d9f03a5a45013a3022a29696bedf7c521d5620a46e80d1d56a67c6abf13eeef67b7bd30e3340e9dc3addfe4b680c48ab146ce03b83f609a55df08391cafdfb2f57b45a7}
\pessHexLine{11634618ce5c0d766e1ccd0c67c521c0e1a314f5ffaaf2d2c90e78dba82d2a42752044cf207a2878156c1a1f44b1f74b39fe1895bbb8bbb60d3d63bd785f36320ffa4523c65446dadcdc2961a1f54305586043816fa659b8d8a3a7d7afdb612ed78528932dc8778b0f72069d87be1b1eefaa64336953092f794e1bb52a733c8e0163827fc05f4b1eb7a39d65f8a0a5e783304d47544a8478fa2a58b8263ac250}
\pessHexLine{7d94be310d5c03cba16a3b22e0dadd2a0125e57c3bd4377f6f272d7e4bd95df4cc580e17944405e707a3e558fc70121462d32fa79b9d762fba0c0a794a099ab60d7fe75bfdb1fdf8f0e6743c2627013391a02604208ae97d425f46fcbe894b54f1f0a1743b9d8a09077a40eb4358121d38fb62413e09767e94bf1a8ed06928a90bff31b32efcbe291913602148b38c15c51748449e494504b7077640de7dd97e}
\pessHexLine{3bd6b7a7c76c594bbcab562a232c938439511ca4959404599516292b83d1609424550a6846143dc6e15218c4dd0e7579eecb9c00532d492954c4768c692796a5a8b155067d7b084dabd329f92ebd35c126ec76907c54da6a5717e29f54df4e470b0a13124298396bbf70b1349cd2c7d8d3a828f791056e2a8a34faa4ee2989899ed93a05b25a292f2e0c0e0d2fc280c42b6ea24242493c5109dbe77168a30f8b}
\pessHexLine{121202df899e1af2551f01074b9a345c406ffba5252158f6303f3ceb4e12d4074568e328a92137211ea99f35d0fbb3ca83d804684db0e233a7e6a6eab76f9f947be925bf11e8e2920ce7068b81035e946d379647e5f48e6616adb8282a329d16fbd102aae48e6f9fc8b312a209c38deb912eb6535bdcb22ba355a116c1a61498eac0c37e31d54ec1a52a2588f0ee68980a6f4ee1f6d094f253be17e859438896}
\pessHexLine{0f71b2ea39e85c755dc40337cf118562332d4278cfa87814ea85b381a1651f7a417968b47b01cfebbe0bc9e0bbca9c9c13fd50416a4d0bc40b6d762505658bc38db391ff45ecbc8899305c3ae452d2ecd7a35dde5015a5402bbc8e7b5977c6e8d7ed7a68df355456d0340ba8cb88340623c0ab14a5845f5567d08c7af14efa63a4fff8707a4924a8ac97a55881f93198a4c3d25d496fb9e690958e4825d5ca38}
\pessHexLine{a2f6d5a6dd00276c41e17132477612e7fb07b2c3b31ca11dc308c6d179be0ac35c9b92af8d6305f894f304b2bbca96d58e33a174edbdb0b481dbe8c6bdb8ab0e22fcfc36117d4021f0945876266ceed60eb3526e528ca38b2b98825ae02a1d3b6ea14cd1d8328e03737f2dd0b353b602974a7a4900f5c9d00204c4572cb9d0156febc067bdd01797f5b6185c53b5c63dc7ed173bbafef2aecdf5b8f79712bff2}
\pessHexLine{5cac1e2d035881c53a19b5ff4aff050eb29c59b698845e9b6aba92eb3c746c39d3582f7657fde5dd87b78389a38bb4d75114c38eb1709890516f16c46a7b842cc457e20e6b82deb7417f92ee4da5bb9d67675cb6bcc83efef3e1ed7cfcdbd7eda79fd0c6ba6ce5420d3e338a2e5a6136881d3a33941de866228b2f7d2637da24dd6929ce5db16badade0b67927de270fe2139bbb6255891202ed26d93c55775b}
\pessHexLine{5205d1ee7251ff06a35927b481519aedd6799c97f43d56aaee64d2e37abcff3e3dfe9903c3e4dc979ed7abdce6c1a96cdb3128e58b70749a8cd0db1144d4e26120ad1e1e17aa902acf77a25d9ea86bdbea3fa7baeae6c45e058586b9c5bcf461aab546309df131a14ca1a5299ad52a7e77869a925f1c58388d7614e31352ac1fa3542b9c22d2d490baa898ff6c7a823297d7aa1b5e64cf4721818451794cd884}
\pessHexLine{6a552d15c93bc1be5b6fcea74bb8efdc0d6e287e6a795796c626c487957a6be434997121a36d086e775dbf1f77252fb82b3477271ea341a726107577ceada796788c5669cb8a0e2819590175eb2d76012a90b46c05071deb48a7d9e1e6622ddd097631dc3fb891545d16721075f37b33371193788750bb964d15004dc282e8d238fca9561610edfa1bda86b9f5bbd1de9d92e351cb61389c26e27d2a1fb46962}
\pessHexLine{04dfeda1afe805ee2baed2624ba60875ec48f39650a496ef7ab117ff2c9a76dba5f895766a4d2d1eaa904ac8209979d8a32999d04f7678a7e7e334be67c1f91c2662830d3af3f29cc159c41f1e4e1b2897e84847fa4584abe2c7a96d9d9757e2526267fc20a3809a3cddec7984ceb5a635a6460a90bdb5c31f7f6480f7cbf949d1425baa1b981b1ea37082d04a2b3e87ccf16b11b8e2b69e6ad75004dfc83481}
\pessHexLine{097cf166a4ab812e5b8dd6389cd86956f2907c11ee90d95b5ae658d7222e3e8507dbc82be3a2a412ea71cc1237cbd777f5a56f9330b5fe48d11005c90266b4fc70a04a33b4f0920a89f6714036b6d1e86b8235555c30c55e4631e5fa327cd2d23be1c7097b352d2811acddc486712ece5a13faa92a27aa6802dd2a42760a4f090877efb171c11055a0e1c56edab34017c785aab78caa0b846e603b47fa650318}
\pessHexLine{f57b05b14d7438372a896ca63fab98bae5ac7f86c11074bf5ed22e927d576d5216d0175706a889291ecc0c853e1d065f22fd4acb153b8c26c2438daec21b59ec2c17ec6caec6b93caaa67f46df1b3d433a44842f7084505e0842a0a25e5e10642e658a3c850dbd6a1d2b8f24a5f7395ebc33790af40c45097366dc3d0a86a5629f5c01a91e8a0b215429d2f2f4a762b4b7b1c76450330ecce094358cbb9e079f}
\pessHexLine{b7298d7a6030c6ec0aa78b59a089c19d6a4b65f1d326d41db3000c0619dbf43b95c4149d5273bd523e0d8c5f76fc5b2da6e6c29c5128499c5b7f50f4435c4139b61abf2857016318713b947d39a5acd81e96ca09cef51f7680c42fe010f58e20201e3843c6cf8abeb22e2252693775f3b007a3136ca0d5c0fd9399da6691a9f299ae2f894bf5f3ea8df39ba181c139481711407162682d04d588244c67195870}
\pessHexLine{7e04e007bd99388d461c8e66befefa3edaa39edcd80daee41df3467a1b533b596bb133d4828d2303ff711f97575a837b05914b04e904f210185419f99c8f2ebac84e6e2b3a09b50b7f2a810b82e2a29b8dc0584073410cc479c779ad436e78e3806cf2aadc78c25d3fa7d57f5befdeae37dfad9fdeb47f7cfde6f12cd5a1c5c1d81c6accd1b25b68f0438943e84b6c24a93456a31ad5732c95630b7d2371f368}
\pessHexLine{459ed397a6b86fbff9fefb6fdf3d3eeeaf5e18cc61e6b477d18e20cec774b956b3288816915e7a43ba9974da378367b1a1e8dc310cd30a28c2ba5ffa6ebf04f9e3433fd578e5c24bf07846879d18ba0e2be532e8335231d35e429b33a10cea6b39c6610d53404a12a20fed8bfbe997001fbfc9971217f035515213855f854123fcbba3b86631c2783dcea48851e50227679134e1948153a1e0a66adf67d0756d}
\pessHexLine{c4763b8c3885f095cd3c96a3b1aca83cba40970b91d188371c06e64e1b053d275178a5738728e197d6ac0f3ffdfcfedd6a3f7ec54ff9ea77fffa2f2fc8c96f3de2712090a2b77d976a4529f9ee22b279ee8d9d8943ce44f5ba8a0577fd5bd674171716e7ed57635d969ba06a38b29e124d7c2df9bcb6160e7793745e09511a6585d1ac2038a454cb1cb57e6d0e5588fee590f922cea769dee32dfe7c3eeac385}
\pessHexLine{860daa92fa7dcdd8ca684f2ddaeba6f24ba64b996e22d4be3090d5b744237f0a8ddbde4ed4362e4272d0fcfec35c08ec9d9e4a68d3a89caa740ad259543495ef955668801418c7ceb5b9420f5898d60b560ead4e81ace2b892e95f66542fc21db2df4f79fa5fdfaa389c60a01a19921699ae036787aa5fa92a0334104ec45a3a08ed856659e44a6b0216d908e2a2eea524e5e7cb117ffff0f67ffca3bf7b98bf}
\pessHexLine{6fcaa66fe729df569d1330f6b89139a4ecf48110a730225687c643edb80d8167b9bea5e5d2278738baf55f06e76f877bde2d60e97ac2944259c71794e955e3e958c4388cd3537de19595635d641ed361faab1db3c1ea1834de89fb3c606012a0b641cdc1e3de9889e3bb0ad54caa173809bb8a212e16c3aab8bd22e2221818f5564fd436af04bcb4455709151f130aa9ac4b9f7ded8c8d58e0ff680501a39639}
\pessHexLine{0c10f5ed6b0421a79a7b25e770dd7535daa71ed3a736be2feb34ebcbd93e50a0ec9c8905fd9a58c9254a937b371519e591851b88090202553f36eb1fe532cb1873351e135b972d835d9c433f454bc7c6825ca10a63f6623dd12d6ff4fa0227fa4264513b718bd5d8b55579933fdc50f6ba19ec5462a4d4a29f23f6ab0f56188009181d242157274e7f682937554951a743ad9e7946bd07d5e382c6942d37037d}
\pessHexLine{abb78805c8c9d613c86cf41d28c937a54e2c68b6ef2e151ac47b4acd720f6f02735b911e7a214c4e184039fe4b39be1deef9d22c5c23a888b49487f37a4df40132b4dfc354468e79588f8ba850a3b2265dfb2d1c5d445abd799beb5b5e25fa53b48b937844c9ac50de44514421a772aa6a5b8b34566b094e74a1d046402e999b865e320047bc619413cfed8b908f8f04389c1c4e0e6b944b56e6bc50ab01bf22}
\pessHexLine{f4b34580368786714fc6679047b0250b3ab039b057c97a9ebe68b92db783a9483c9cf5e447da991c324cec40bda6a1c287076f56b1d03edc537f43b9ac235753bab54bbcd533a826c65eaf14a5afdb3ba6334f39319e33016f9dd2b8ca702243da4bd8580eec5986a7c84d651687aa84c1487460a0a1605aad5776c1d76fdacf1fad9b45c1c7fbaf7f783cd52a37bb89ad91b5e25119a2f215b7e5c10a5ff3cb}
\pessHexLine{f5879b38b7653bf86d94d68bf6fa5a5e943c955706fdf6f1e7f73fbd7b3cbbe9159ba48f54590aa987e62c66e580142dc7d1208f86e173cfe1867541444fb5c957f189b1b47ff2ddc8da235ab1a732fbad6336e12c47a29e0e2f8155b373d3abe5c646bb1faff64384cd311e2df65748aefaa65d14a1dd0df96e7d1ea13c8d2a78a26d661128eb88ca85064f8e481759115ab37bc346db30db6130e156b2c1a1}
\pessHexLine{d51d5e0eaf89faf8567fefc3b9479ca0f050cdc314cb79bcc451bc5834609778c8271e6269aa210254f89c6f95d0c5021edc3b37f38ab87f68efdb89d3ac5257f5b13ac6cbbb138a564d440e6e6555e5c6b9ad49381ef5c178f1160e72fa0a413ba659d7efc5fbc740e8f672d0316857da2c426046655e0cb3233c2268eeb6faed4bf57d58dc5731eb52c956b2b5682ace0277b813f40febe7f1eee127deeb5f}
\pessHexLine{deb5b73f9f9b8f09fdaa84d0e633948ba6325fdf7e176cf97240e4b3d3788ee1ad9fe3f02e4dc8d576bd19a611efc4fed4e27efa4de143458bf448a2be4c5cc2fcb14d5642aa1c5f5b0f71e28e5209a830c623ca3af58a5c5fe14ec8a71bbbe70a98a8eb28ff89df4dfd5e1adb3760b1e01a161c15cce33a888da26d3b393c54056c5566633675df8bfaf0f767e7f102fa0a1aacd901dc262291cad1a6bb14b7}
\pessHexLine{cdb20501b0c6ccf8b96957773adf71dd0cdc09377f27e413c17d71dba05f0c9e316441d4b80cd526b4de4000717921862d82d331701c78e9897e3062476bb40ff355919fbd626dc67adc1ea247890223355b293e8e19993535b4c331fde28a48a9d2a178a8d6fac2cc6fd96d5e15f5f912ae0e4fc73298c52deb7020736133c25784cb73988d510987604530dab570e5c6c081d14e5641bf13f6dfdf09e69d3b}
\pessHexLine{a9a21ba3e4de621771ab11e92c6b925b21757ac2ba96d3c450a5ce9851b6daaba0eede228f18eec73b40ca6596d0c25151cd1641a618d7108d17b11c0dcdeb9810fad43a8a45ff3e76aaf6881b9b340eca5409edbd5af3fc6bae80bcfe31e1c611b7d13ead7acf2d993a82ed4568dacd30b97152028c4165d80cc1a2d1b56f4cb913effb63d17e78d7debcc0d5630c95e4203077c80c436095181d72bcfab8da}
\pessHexLine{4a4a06429e91293fbd821db0c9591e3f3cabac7c2db6fef8df3fbcffe6c7beceefd9b9e7335e604c282f5a370773bcf6900236f4e9e2188639c9cc9813aaf25aceb9942dc569b19eb912ef8bbdd3c78ff9bdd6ddc93c959051a4016d50a0fbacd689c28a687139871db8a0de608cca400ab932288875979510ba9e778312ed7c4e029d2c2e5d94539585b51d70063b1a2e635acaee7a0fdcc12ad1d6c9840496}
\pessHexLine{12870b5ed0c20ef55a797b02487ab3df736270722ca1d717a7b0745d5cd72a357010bf11b5137798dab66e2c6ddfa3976c0ba131acdd0e012211b5763b1ad8fda37ac649e327f704bb630ded8540f5fb660bb1a3d3a4aca0bda87d681595ce0d95729553252a147118e8ea777edfe3dfcf7f9f692335838acada0cf1602829be3ea7c98c2e88350d847094fcc45676d5d24c62f0a8ada02d98d3ed6817526722}
\pessHexLine{965a1f553529546c54b7b0a72a454ae247fa7d83fe3bb7a6fe60e1bc8e66beb0090902e9f1ee6ec67ae1f0124e2a2e15d30c43e9dcd564521f5b0c372df45c834daaa633d12d31f4c623f7764ab966f420823d6fc63b4105e78ed8820391b4ca953cdd9136d5a27a95d2348e6617c43bdbda23336ec89584b6c89ab82f16a1f9db2ff4b3c8e405ebcb3b69a94cdc46c4ff9d2859d036a343c389cb3821cb8097}
\pessHexLine{bba06e47adba8acf60c6b8a69e4baf7fdc0cfa740e722edaac3fde566b0426874553308714c3b668b6a233b905770388d230e0e082dbd8206f9aa90ae020bf22e00b741ac93b6e580557030e55d5b74c37adf6ff460c58ec6b3b6d9be48dd9d5f4630858f0d21f8252aff99517a73d45303a3dc90fe105bc4a55c62cc7157056e1558920c32724bf1520376d16fd4c4e9d76015ede8cf8e9c4e7b972685b8796}
\pessHexLine{d844efc2734fd60c8d8d620829a13d9c26aa433b9743646cee51ed88aa2e90fcecf6be1916d9cb270a785a3d0c7afeab6388aa8c5ef5e7e8f526741e1653165ac153507d64ed1e30a8613e22c4a944d13832b9bd37bf7bf8eb0fefcf34a4f4a767252fa5012d5a65ce8d31a1bea24b1e7d8b04781d888f2bcd337c13ca707ac55e5442f864dcde254f1ff1f96b55f54755a345e68cfdd81c69294730f013f45d}
\pessHexLine{33b74a429a7aafcc6fa65c9c50bc10b68d937f6b6e062587bf80028a57cd894d5559bf0031a0dd1de6d1aac80c55a10fe7c555b6b1dd3b1adedacc89d135138a514eba1bf3f4586d6de5e7e6f15914ea4134307b2c7ccbb1edf55762edb947fad7cacadc041561db9a36475dfe4e327ff9684d086e72bc897c349da515e5d2e885040af78262854aed46c07d6f91b06a113150ed0eb6acb0ec9dfa78e778ed20}
\pessHexLine{f3354d87b3a55e2f40a40cbdee5c1db6c686d394b5b57852299caacc19c210b452cdebcdb9bbb12fb28111c42fc90880a8aae00c2a56bb717857dd5795512935cda1aba1f4aa622c5012d6e63021c58deaefdd78fff930df9f1c35bbb55bc1182fe2c5bc977000a61b517b3115a6ac0fa9b81170afc846c9585921b9845b8e28c45540f76e7dbe88391de8f2b90ae50bd035ac0ed1915282cf0b818d860c92f0}
\pessHexLine{f7189cea555f1928505929092d1fa30d6cafb2e8e354e4c3dbf74a36cf698f704d6e5cf9aa32eac9b913139d52ad58bcb410f5f242c7a21a0b3861308e333b416ba12fd15d8ff9cd3c69d0135e2a5a1a9df1a9cd8d87418d923326413ad48b94547ab18c2020f5db8f4376879ea296cfc938d2f330174dc35b8999db369f568fd51f56c1ae77e146ed0baf27f058564e5810ba8d0226a62fd1bc9e50c189e65e}
\pessHexLine{a0178972123a43c547e82f57bd30e1354cb53dbec5553b810e9163d8d58af22809844adbdb0efe682d6ff55ed08f1e035fe2214f9b99c7c0a4913cb250b82e6d212f23e89a5a626267eda5acd08feea28ca851c25cf3d6bafcb6bdbb10009cdc600ae46e014e0ce6db1a8c2fceec913f45633a36c6be42171c8987723d0e1942abc6d0b0f88a585fffd01e4efd0572705af7bd8a22770cd40e7b9874ecf38873}
\pessHexLine{43d16f420235a9704454cfd07dd1dfa7a175d95704fcfefd3ab1e053791313137ecf8d3e918ca708c8c65771292f4028923e9248bedb544355c72cde1f11dad23f386fc47bd29b7e361455680471c7f5761bb1a80ab54375127f16bb98e44561d427a3e2a7e29f46e908e87203e3adf137f6dca70cfdbcf26e94c6a772a6e7745eb952c87fec6c5d10694a8c108bf00b4ce24fccfc594b4250790ad4a24f31d7}
\pessHexLine{fd9847ea3cb906110ce2b055eb3ca2a5ccfd2a76cf82e02a742efb2d52ee19e8c856cb165b472da98a6de7a279e25a4025b2354f551d4f91ff04f5d7941baea3829eaa74aa1102a7fa63115f8c51206eb565a71053f1ccb969a336de85ed35dd88a9eff7bb0fef1f7f6cefcfe04c4df5a9151b61754f27245dda0ddbcd3246014446917ebb061218412b4a89bc18a11c6de0713b9e98f0efe67c386b0b404b07}
\pessHexLine{80a24cd9714af356dc2c585a37aa524bcd02e1824f4d793406c58c756c94b20300b9e67e37e2ef05c14ff236644d183894b8053f73987455639c2098848c89b241e70a81f49e987ce6b01519c1d6a6de7bbe1bef9c0b3bfd59894656ec3485fc172619658f65c5c1496d9b1b09ae62b6f6811fa2c17d18b138952751e57827dce397b155316eabc7ddb93347123c0dcc2de055b4c58a174a69d1d8d984923096}
\pessHexLine{4e93bb91add8ce82c4c7dd48bffbe9a7b3668079d8c0a83aa8f0f994057ab50454e494a271a55142474a1843beb4d1b4427351150bcf13f2faed7867bb00db958075b84d789284e5693b88088c7b7d4a7dad3171b6cf6647d135b3db441d1bcd6401efebb5f663a8e3f2e16466e670d75818f7e8ad712de8b9fce7940613a66dd05ac842dbdcc3d2f5859c304d7e41ff7e9adbc1fef0f0d753e5c8c4a8831617}
\pessHexLine{0bc30a3b581cb066c07b2a429e540b0b460f78d56f1a5c373a7e9136f2c900e1ed60cff2341a79c2c934a08d43a1317b24e44a301489dd7cc7730e41dc432b137365b1f120aca11c6a43b81deed309edc58e33b5ab9ae580e1060dc71e1f3b2e6b05e99d9b11dbc2aec28a985ee6f472000f87485b1eb358773be861b3733e706fa7d89669d31f7ad6cb14eec93ddd63a299aefacd7c9c0829b52eccbd0571b5}
\pessHexLine{c5b572053fd21a7796cba7ea7062bae0ad16c1316269f3e188661b4a4c5834d3742f7aa60d91055544ec552218fa9a5cc5ee58d6b8f352ff7341744ffa0cb1611fe340796d80c68c38a7603dc0695794c006a7b3d3ea939143954297704c48fab758b45d09f77403773167e59bd1a3aa7c6741e47138d057e52be18401386414c373f5c728cca23b3d72d120ec8b97e02cfb56acefd6bc009d88e822fcb70e51}
\pessHexLine{7361211a0f105d36756455501354ddf261aca79d6205d35ad357c401dcf8e6cced682fd674271416d1f62479a01f3754bb85c3844f5004a9d8048fc378d1722621ba2d3c6a5253323fe68e5e0ef934a7fe89109d7a408cc659128aebdc071774a38e26a2c395900a1aeaa2df310c65d4b9b831f687dca080286a84af8cf7c239852061d5ab14458da5ef25802886a43f51ef56b9444c0f35e316026d2b4a0e0c}
\pessHexLine{951dce5bda823ed6fccac0dffef08fe316e3a4c91c6d2784f8c6dc0a8525939d538046051173c19c3937543a1087d0f6ac4a3f5beb0ab15ae8cb2be39e1fe74fbfa0674bcfbd55236ca2135b148f931e9b06884db0d87774e10aeaa3184f936c023d2dd1bd26e859c6e1649b8a83b863de88726919a16aa04a21fc2288017e33a569a3a26f83f65dd75253fd68c6baf2aa80e7656a6586e9ed0072d21c365c65}
\pessHexLine{73e82fce35e9dc9f2b79211898a11761725a438d8e20410be6a05e13f20a289d4c984d168eaf481b0fa534cc821dfa3a28b8a84257cf1175172b1559544dc1f05439236060f1bad0c8c49f08c0852290afea80eb54aada3f333009e4999c42f8ac1de21254167d83882da7600f1dddcb081abc2ee4cf4ab8274151952d481a3b868347115553a2e32c58655285525486b9e432c50e458d4510056d96be2a1609}
\pessHexLine{debfea777ef376fee5f19b13581596e1728b1374a3dcdaa1dc80ee49477438665c941b3c660c5db9993e6c2468455b85d1cd7ad5777d9e1e0ef1ddd2386f176bc3784719780615c4b5d1a3b4d571abb7e9d96d5da50c0587c65031993abdeafd5e7469575154fca113708e1ed6431d551419bdfdb0267d6d28c77314b0026e8751ab780d914bdad45ff543fff8f8ee6fede41e6cf1c78bc0657af062c72a8639}
\pessHexLine{97a3944d2042115cd0c2995aca9ccb899ba68253ec8e8775ceab627e381974102c14cd8ea5754c2704b6023d6b93ee4dd1292bceb8f1be984fd95e09b8e208310736011c52bf26e0e9811b7ddb7a7d332ffa7c2b6a1388c8e1c7ac1d88fc6a19591b93b243aae3ba2c385c50c52b4d79559afff3c3dfdf9f0e0d1cc786e28d2a62d60f170411d0f1d653b85d05478219f910ed135f88dabc2b451865ca022f41}
\pessHexLine{e5e83531bf6defda8febfde9fa390e19722603592cd68c6ab32a5733aa2cd8284c959019114b53ad43cf4948b62117eeabd2871baf0afbf95ee32c01e268d9b617e9f722c4b4fc889d68e384a4f299311f386482193a15be135d56812f151b4ba5e8e65e95185eb6aa146763b46e61782de25c3c22e66da0518cffe6b6684d77639217d3722a39dad2cc7b331539b30baf8dfcefaaa727c3dc02b5c55830b910}
\pessHexLine{516c26faee387bb00acfc0b0d1120ab6da457b387d99a2efa6e8afe6a706d9d7863d81b9da82adc59a8e936fada080ea49c579909637e1062525953365bde57b40a1266e9a38f7a6f97ebe6a557db7fe6b9d43d0aedd23c08c6f3a3aec1c248d8dd6afa85d8c5360ac0fee4244ceb23900a1604c8e1c307574f65f13f569f6ff252f469cda9d8a2a37a8ce897006a116676216bad6879fccf0eea8b72d7cc3f1}
\pessHexLine{24d365f81c8da89ae75e1dfb14e12bd3231c17b64a0b76049c08704ed8e895aec3631e27ccda92487ba1055d40ed30171422d6877855824227ef441c0a59bc00ad4e589e2162ae746e519c32b86de4558e126e5da753d38b0f642c05f5628cfecaab02be7b3855454324cf0a3e8858eacf1651a7d72061ac56b174a7074bb5b41444cf190d8d2397e3c8a9a3857923e029b23f66c9d338dcaeda6c685c4e33c7}
\pessHexLine{a1b4c000749c5827b4125c1496d0ee1c4970778adde332e3d78d301f2fcbcf9c57043893329f0931ab54c643b45930b76ab3659c51842fababddf0a65569b8e17651b969e87966b899824ec23dbf1fd3fe439dbd2914091e41e72646a804ac0db3c4ab958b389c4cb431fbb4113cd4b73c7c89b59df7ddb82f6845badde84210620e82942dac3546ec118f0becdf2b8ecd566b76229bb39a187ce51ad9ebef46}
\pessHexLine{53cbfd90a70e146176a59ca985c2691df6e3038f1c3b96fe96d94c49ab68b7aa7f44287a1d2ecc934e13a17093ef07fbfea753a60290ad7a6cae15834040e2cc1a67fa86f9e04eb4734541ecac128b45043d1f0c971db23bbddfaad71f2546be7e7c3819e0c74b8edb9ba0c411b5e19228751432d97471757c958508aa88d76e1d811fa1a3e38684011ea5797f23ded3e8e57938cfd858ab5d28b6b3a10f5457}
\pessHexLine{1bb3765b80794fd525d593404776a643e1308bb0ae6e31b4d46f85fbcf1f1edfacf353c25e5492a200b3414a8233c290f519372785fa57738ce4a90c2e517e6799ceab46ff985b34d7d66b3bf020229c239fb7c7243a7e0a1207d8ddb3f1b5c306162953ab65317256a673419c722010b05a449c51e5b8cf5eae12db4fd1ce3a1b06c699b85e95dd5484fae161b3d167de2664af1d4f132dcb4f18a4252123a5}
\pessHexLine{66b46b384af45739c111eba4e7fbe7533184c9015d989b19692dc8a155c2543ba3e676046e386a364c79248476b972b455b003bfef69dcad882fcf960917a124b172a858bfb9440fc1449c46cf224c359c63d7b7b29788ae7eae179bee9cc01e3eb1fed5115f182f13490f1036018931395f1ae1706ac7ff4940958b886e99eec475dcd459e83c2a59d8120834ef877e218f0a678870b84857f51030cfdce79a}
\pessHexLine{1d9d40395e8839e2e76e23cdba51dc405553b94c589b6a5dc3fd98178d06787ae887627a369bf61a3e899323109527b3b4265b9d43dbb4026a93aa307683481f45cf2c48be15f0a9a7e2bc2d17b810b97ac84b14b52f556ffc9db97a1db624e3b1285306e32e5439c260ff34ddf0d68aeb0af2dd8bf7fdfab1bd7dff304e3ea30021537448c28a050c84c726f66708f730df228e200e97956d82a08428093ac6}
\pessHexLine{3484e73dd2b531a52f11cf3b2900474fac66b846c33c378bd1d286671921452252cb038535811c6e5dd143e1820b6bc37125da93fee31fb558ce9c2e8559146c62aa53b42a0e29712e6db940e5ba879b0e143b233330a60153ad331995de654aba154bdf6d3f9c407d55f0a8e73621a9cca75093d03096dcaa5a19c953bdd1b969a344754d28505bb563c3a6ff18f9e7ca3e7c690c408c21261738e9539ade88}
\pessHexLine{67d7a0d52ed2886654a73596b103e123e17e242750359e21887cb456ee47d2bf7e89865995e0b47696f6b98a36674563ec6166a3e77e0ad7747adfb69981d948c1b7805b920d1c032573371a4be405509faba5197c70263e2acd92026262da98b6bb631ada70a3c949b69d86bbde15b760cd16b4b0d7663b2fc25eee3d8c3430985175e30aac8f25ba125de31e5a25b23fa979080770936485467b2eb5b1fb68}
\pessHexLine{1cb976537d04fdf3faf1f1a41d9683cca43f454b4295d6424c03d79ce81b55950a6d813194a70fc5fbc3448e7b0fd7b3489b8dfdd637fcdca4f5fca5ea8f1895c305b4b002b7d593163f33b986f13886cda16d4d6b6c11d46e1519b7b4e951db78d45c89fab4eb2e650819eac1f60035dc44dbf9dcdb8d52e3d85a91e8c9770cad32264d41e9ba77a53283625fe44ef766ac6ffebbbdf9703e05c47435dd02c1}
\pessHexLine{5a069a6df00e4f0d5f51b8e987689af6234f0524451b3308f114e7144eebec0a00fd97f5f8e37affee61bc1051b824a242ac129fb6008bbe9816aaa3279231dae5f0d812cc18e6700668513874ade57789e216d79a37706ffeb3829eca1a885332585f10432fca5ff499818a84479771141b834e3fe6e7d84652848cca4fc0803de76b33b31fabfb4bb71e4325c5954a233d83e0fa555aae99e113dc74f522b9}
\pessHexLine{07c0e30ab46f94697c4362770f511995137327e039966716cde88b3426ab8b9235bed3a9c38194f33b1e995a3b2337bb2d3ab4c25521088962a28161e7ad605f06c79efd46ef387fd0d7705660eca93bb1e33e14ad205a29fa9eda989bc3a718557f9b8a2bd3c96267fadf6b03b34f615fc8678b8ca1bae9a7789e5d53a90a0786c38e907b579474845cb0985b652c7d52fa9070982fda38fb56b427ebc1f7a7}
\pessHexLine{6612450b1ce5174eb92d919857124608a857e66c1cd6b428a62f874d3a66228b9b58a1163dd5b5b3c57f159e7af34c829193a3226a258aa09ca63f87637cad0b8483c41c9c16ff62dd3b0f1b9a0dd7dfdc4356b98827be2b17a19e94439e9bcefbe69da1fd72d9c3861593205a78544b23d33c5c6d58aaaf11c8c737de38444f95557cd3fb3037c3d1c5f45c9191c97bb14ae5e3e20606780919529121214f51}
\pessHexLine{bda0fde78e137881ef79f8e84cb47f95cfb584af65964fd37637670946d58b2d994bdddaf08be17e9ed748071ffd8cdaf40ad698d6b2d9165447e8f2cd66d15a666e877ea17f315a0c675b42038f66da910c9250865b1283629b28552bc8f36c7dbbe1d2501536e2c48d52796d96f229e04763e16793049b59c5723855abd0562fe6b950ff6b7ab551a049398565e503e7d4623908010b16376695f7bef97aff}
\pessHexLine{f0f8e36943a12a79ad3d7b2ff0be1baaf82a3ee22a51495a8b47956f1a611b2d52870a569842a65e204a0c5bd0e0da35c6532844994f0f0819aec79a4eac7d636a1e10dbd3225a8248d831f7da9953184a3f5e7f7bb9b895bf9975a63c457f2bd69342cc937ee8592a4d283d1e7aa7ccd9e9e5085dc6a92fe50ed362117defa3d8b6c819004449060551ce9e47b1caa7b7821ee17efff8f74b91037a8ea19702}
\pessHexLine{bd91432ce6348c92b4d242c6363989cc4ca51a5f68c3e971afc12d1dd31a02a7377fe7a799be75e204daf5e76dec1e5410691ae4f25904af4dba3ef58e0592bc894e79ce710ccbfa714600566c5f19f5e5687fd2db3c34145fe86bc74369d2515f5aabb96bbd4f5af66b3b5cff44ee3753a74aaf58f608c88b7dbbd8d7a1d55bf3153a8602ce7a7710a3e3759e348719f4f73a82da4a259903257d399b9573ac}
\pessHexLine{48857e95d55f080bb74ae14714a1b401ad2a8520f9b50ff8676d822b1a1528f9206087f2008dba87be6deb0c631ce6ef38008285f5fe0e79713347e7ce6272bf99af91bf3f0344bf6bf3c41d22b26f953d3dba67830b5f3a75977e24a2c6667341ed40fab4db28a3a1cc87ab0d5e99e23af55ea0433be204539489b7afd0b536f6c878598b2c1710cb166810cad7fb1b7be278b05636deab1c65135176e8f34a}
\pessHexLine{52f9648af2f8f7674582deb3559aad8266e89928570babab2ee1c7825d8ad727eb2370846d117350a24559975e6d51aa7533e0a7599acba0d5d525b2a5ef270e58045738e2d4e6a76b183631132ae9a5cc26683d33ee0dd69631eb3c3c8ef3cda01f7b96bf7f7cf3df27d55eebada8fa22231415d229358af0d1d80ab574827008b26a99387c2d69125b1c27973d0e19cb2b673e4f09ed494ce505a4563292c7}
\pessHexLine{4213ab6784fde810d18b43d23c2d65f49233f366aa53fa7a4285da9255df23a22d5caf5dce9ec67ce19a74f843bf08e7318e920471f5658f895a679daa3abcde621eed7c6a7b5a8a8665ae26725d32ecada09f64474e4f0edb160cc5004cd540b5428c522b98f96cd50b11075f7cea1ebff1181bc3101bb363ab44d7cda107fd8a78cfd6cf1247989bec6dc9c5227a4b504dd94e640c254e1c1e511b8ac3c72e}
\pessHexLine{cc189a904fe2625868355e3b4cfb14f344f8e3d4cc8d0bb2c29e86b568ab539044d9558798a6190b5aa61c5a1b7d78946a2e4e6aae11c1f07b119f2f1eb680b2a4f0a7ddb48598edcc48b3b510b6f88d0a3c7dc4dbf4c121edc40b0801479f57436afdee6f7c01d0081c0611067dc8b23cd25bf89dfaacdcda3104b479d715bbbea95ead960c977853df10eb49aea1ef453c2ff91d89399509e125ed3ffdcf0e}
\pessHexLine{fa9efa7d346f0687ba21d71e297621811af93bca83a8ff2b216a5bde8b76d1f817ea5272d19b1160a1791e89e63a9956b0cd4fa3ca3e8e5b20742898b6597627b6914a8911a33237c39d751cfe7c3a823995cd71bb33969b15016e6463e9d344a80549ccc15d9e413e25cdcd4bc610b58f2e707c73d1fcf14dfbeb5fda5fcf276ab5f1e0470d23d59590f40eb802a70cb146b219079cc52cddd0a6dc58f1f9b4}
\pessHexLine{dca186ba7dbab917ff87a8cb8f67bd3562d84269156b5e0cb6511f2d1b596f772839a53a85aeb9d629cab521791c10b73edf0427f79b89e65fdfcef5f7cb99a1a83d56919b0883e9958c347a535ef5a8618a28718920286cf513dda101abff2968e87ad13693c6ed80078f7abe0d39fe284b84a2382f6e9119dc1962298826676cf484d21832690cbcc77e9803ab88f74983679e37833e81c527abb29365b304}
\pessHexLine{4dbdbe4c51d261320a4baf11f4c6c44edda4cd6d859caa80491081122c1125d8c2797a4201ba6b18e034e499d40f2d98e2c781cb15ee020b324909a1425751b0c46368177dc0d5e9964ebc66f47cb57237530eaf0877a6e3ac3f6fd863d869d2baecf182f4111347819ad8ac9226e65ab39951c0c7564823616045ff7bf1fe7ebce75f712273dca3d248d05a506255c1e768ed49304528403f5fe947a9adc1ef}
\pessHexLine{278a8706b5507435eaedddff4904e6593ab5300554a838191df8b4074ea0ab0a7e8dfa802d92dc943d856a5aac4226236c85b49dd99b7d2be6130e7fa1eb97514b311abdb0bc90a4b7c8e9ab06f7bab54b0cb3cb736b412fd1e3d4ad709dd696e5a2314ee7cbfd98978a94aaa9a88472504a3328a729ca07b3308aa575f5749338c27401d3c099adb6a92ae2a06577b8e2ef477c81db789fa61044d0af5bd804}
\pessHexLine{a2065f99432b5dcbd7752dacddfce8dca4d38b952a1621da232ae0b199fb31bf7f7f369fec2d6a485a0f8b736e417c6dc743c6462f16f5dd5c9a0b093f9f4e83c9e28a380aadd77888b1dc8af73f51807818cf8dc83934f7f550774148ce0b226e6ccf15d4e69173d1875edb8de325d496c4601b731cca80c20df33531cfc71a169a5bb816aa080deb27bafe3bd0153a49eaa9e9b79686630d729b1c0428bf75}
\pessHexLine{7a25436b57a5f19e221e65ea5f4edfe9a1f2cb818d806145e259d47426655bd11ed1ffb26bb6e8f836501cf42d32b3c9e994c8ab37374bd5e74e885398aa0a679174470c137114e13481c351c621e3d3194aebc257a193e9b6582abc1b4d8118857bcc2be23d3bd2400b5febb1552e387120d95e385c04005d00655a9c6594ec40214adc1e4f18d5648553225caf0878de04efbb287056a6d4f77080999a1818}
\pessHexLine{ae3976d7b44c043592f26d4f2a4c2bd28d49d302dd2cfcffe126607cba5bfe6eed3717fd732a11c85e8ada447d363d7941643b2bfb14ba9056d2fe13834ab60124b93711409906ed26eadbcd24f7e9e0e6799aeb06918eb2f5bebac77255bbdb95c1809fe540b3895d0a0a31f0b38bc0b9d68f18fc38fcd204ccf36ba29e7fcdc3a3a122c2366bd0de2cdc6358fdd5843568526146ebbe248a9bc3b5a7280b62}
\pessHexLine{0ccc3844bdcdaa9e229ecbdc70ecd34370113d092dcca05cb0499adb0bfcea878b30eb55478f6099994b3fb06b193bfd4790d96f77e3bd403854e950b6b64a209c00ed14b22bb861ce65b45244fa8df00e43720513c74c55ae87fcb8ca47bd593bfeef7af7f8d2ea09fcc947f373707a598ca1e847753b15c1252774231cb9f69cf882e74308b067370197cb5e4d39028dedcdc3ffb7e6e75bb02fa583834c15}
\pessHexLine{23957b842c9c77c721e93e7c5a77c0b6ad089e1aedc5a6044c4f36c53930984676bf12f129a11ecacd17e754588b95898cd6aab8c10cc49e6a47c25571b5594037ad1a54e0369a53282876ecb9ede1e4753fe0a9964511e516d66fb3d03054d0140c29c117399936a2de0c48f71c1a6d05cae341e02f455c25422ab7637dd62539cbabda0689b149534110dd692188b705329ee8558942ec7821b22755f50f97}
\pessHexLine{71b18161182648d3df8ef9f59b879f7e3a3d9ce6c65a7f4ae11e465f85d12da34c6744d83aa3e866cedab378ecf498446d4ae2c0a2d3397a3eeaed685f14c3be940d7f48cd4e9e7d23efdf14cfa2eb3fe8d753e9250fa02f13f0f2aa5a284a78e275ded3529a6e06fcf79f96b0ffbc58312a7bfab35b0d93ab5331a6e2a3b878a0818e8e25e550db0b68c7a64046b2589c75d849e104f466c8ef1e1f4f65e791}
\pessHexLine{c08d341e993105cf708e6c62a999f1ee2252d0a9472d1ac46cf49b9d5eb53d1addc57c14ff66a8e7aa6bfad38360bedea0d94ac8e2c64a918285bde328a552c58995751c4671ef35a65667a3ad0fb5cd726d4ef373b8a3263e478b02630816e363a8b7630f47244419b50c8520a31bda024ec8477f137d4651ac8c371672455190e8f60efc5eff726a7da2cf454b554adc0b1b86a08a968eb04e2779299f17bd}
\pessHexLine{6eb12c61457f488a6bf5b4a0d89d8470e717febf0feddde20b9e1c175746ea16dd56290d5e9b92b6d1165fb13048a38cce619cb29cc199d461f086da55e264a2de89f7fef1cca26c70371172e486cd346d00ed6f14604317c1492378e556aa94a09b78392608342b89a2166643ea95dc79485ab437c79cf4f928bd8a7589a635e5fdad727458c8cea470d5abfc0518a4c321c5b9b51a23e7d9e2693b85f4a6fe}
\pessHexLine{a3576ae0d1e74cb3c2c9451e5a9d2adcc9338c6f33f3a7263b15a088955b516948fc37e6dac2f55a192908026cb4d6f4c2efc439f7064f11477333c5ff161705bd0a7123eceb94a5b14013a816b7d9f833e92f0aad6aa751047b9af59adec2e7587f7a384dcde568a7f713ef0b57f525f45be862d1ff3744849d703d19dab4a5624387be99a577fc50b77edeba13ebfb877522eb405ba656e3e4e60cd722556e}
\pessHexLine{af8d6dec1c2a74512f766bd319657d8bea22a0010508d146ce00ae755e7cfbee51ffc987374cea293fbf7dffeef1cdc92d828b027ac2cec844341bbbaa8bcaad5ea7f617c3311de95c1c258ca0584360b171adb18ea19d2b89f23f3eb4b7ef3ffc78e69d71f60905b0f38e03819ac4d270a4903c1aaf1a25bea6e588bf431ba84ba099c7f857e126cfda13d7f56b61cf822d9c7711384c8d6678243eb452a3f0}
\pessHexLine{b4d6604200ac6a9bb581c84943afbd8c3c781322bad95d1b66f812ec7f2f9ca2ce7f5feb2df4be76ea2a684ea0cce2276b4480955494863357fb9c812d54a647ea8280a2fcca060d358bdb210fd366dabcce9a4caa535a4600231f1319f130279d556f6ff591c35cd845a6beb4929ce046c552c46250ddad0087b91df2c44fe3cb71f06e11d333e4945cd0ceb7e82bd3eccff50857179c4e148b889555996218}
\pessHexLine{e050f1a0cfcd5deb283b8df84c8b41ab23e274146d4b83d1348189c25d0c326b4c162cce10e94918a2df2a8fda865565cf98ad7f76b5fb217180fff98cb63021a13403df2a821514a1e1c9e3fa8ddec616e63029263a67202cca3b038b2b5af6c3c8f3ceb7fce9a7778f7f7ff8f1c5963d81844305b9ad795c04d58ddd17d75dab0b7162186b2a3d74791c0b276a83186d8f88adeb9ab777c921607bf949d1ae}
\pessHexLine{113a8a02653b51611158d2966ba2c5e2e15eb97033c7dcb07a7648c74e3732b7015b5f37dcfea45f3fbe51123a743adfd11ffcf6cce7bc88bb37a72f59510d08982d330aa3eab7474b82aba26acab2082e0dec98515089011f95348c5b77221f776017d6ea9c53a6faa4fb13851755fb18ef5089ec64826d45b2b9a316f50fac6dc516f117c5cb4d10ee9a8ce579c8670d53ae265a55b560b50904ab76f0f998}
\pessHexLine{7614f7a62751ff1e2f65a575ad6b1ade057b907ed6161567ab37637ef3eedde3c96d6da15157f96c2bfd6cfce253cf85c39accf9bb6a30fe377ab1662a330a6591339c7815c66929de5eb74f7dd0cf97ec937190085f44b564d249d0014ecaf063c7431186633ff1c616c4adbcd113d2bdd08a5ecbbcc6f13f06fdd800fa51aff3c7538e51295ea5726e3815a88a64a7a6bd6296197aafc8022f98dd9ecbeb7d}
\pessHexLine{4e234e6337b383c239fddab4c7c7b8cfae6d04375615fe10221b412c0caba92e86bd851085d5ac9e209624acea67cb5ad802fcd95ad4c9a13ed718cdc7681fcfa5cfbea567460573125a509097a966303d263ccacdad92405ec757a5697a68f7da0dcd5b693226316f2f9b4ffaa79ff7e7491943b3a3384a1646cb19e5aae33a4c7958a4ce6dfa779dc88d355c0ce2eba9aab31003b2e6dafde979583ee3f98f}
\pessHexLine{b541fbcf2e44a4a7c80e4ace2b7beec88d7e3fadfc7a18511b5c329094a6354769179723218870bb923d9da5bcb4845611f1454ba8560e6b94dab902ee4bff57dc5079a1efbad712631c411f222be5636039f6e254a3f45784fd8f3ffee544b9771bb4c79716a97e14466455f413f57c5a44edece538647468cf21f26573234b6198a97f2ebe22dcf73f3cec5341282b22e3d78cb31531ed3c8441900eeb18c9}
\pessHexLine{a954336d1138255b917bbf6eb4ca44c855b51d5749b7033ed19d97ba63f256f244daae6e1c1905b6e8631416891e93546e6ce9a17748b42d15203d8b159499ad1dea86fe35713f66db2f31adcbda01c34e7a8a6988ebaad6342d0aa288512949889656d1c994a8afcd39265c23ed40511cec35319ff6e949cf5f3b4c5bb802133b58a12c13a15296cb413452b22a4a1009536a308b69bdae5d62f518e2f0e155}
\pessHexLine{3ff3b29a344665194e5054fdc94ea01517402c8683b2b8eb8916706e250bbdb869e5638a8709b7c326e155319f358ed038a9575933f6d063326c66b900a78b7321ecadca865aa7617408286a1d473dc2f8055fae57053dbf5699db19241082be1ac310daef39f9cdf5a78a895283b2c01874c61a6c88547166c1eb3d9782dbd9eda58b7ed34be2cf6cfe88397a701341386d0fe57cc13d3784b85c1405d31f9f}
\pessHexLine{b472314b6f428483a997a05a5dc6ba83358fcb9ccb432b25daaeffac6d382c6a9b68e7610f87d39f1025582f71b262d09ede38582a21d59aac137072e336dc4395a15d98a7a80433b997e8ebf75a3a1b65afb8133368d88aa526aeabeaa21fe39410454c66c4c9bd048faa61be19f034d71964868bf2f93ec014564253c16ac27538e2f5c7ec8956a76af3c145e762a290e11865be3b10fabbc7f7c7cfc244ed}
\pessHexLine{b99da1409cd2993ea46f34c8d0c195873e200a5f418b256b51e181a78db83be71e1c8e576cac8543e75eaf0afd42db1afef3de5701ca54c4a96d57b174f4330b0cc13fe94fac5a50229a629b222ab5e214a8b22640d16e17ec23af5f4277115b6d03a158e5daa4e58ab41ede8583a3716578eea86658187ca84ad6c0078192292fe1f379fb633eedc7cb9035a0bae2697cd7635b5368180d056025602bd8138e}
\pessHexLine{1949d77190036d092175fd6df496f0e1b91d92ebe33f9fdf3c28ddeca67de9b9ad75d134941ab34816dbc5f984ddb25e82f253d41b76b4e436fa4962a60932dece771f5b652e7a1eb3967e351c5073986953da9ec1dabeb12ec6be9179faa8623654c783f2395255ec1621bd7a959730a9fcc924e5c5415065b2ae9c59b8a4ab64762b026f0ce3a0fe18badbfa70a6252108d4315bc7a6972e021c5687bf1ef5}
\pessHexLine{c989f7a4d3913e87c249489c2a120babd4a4b71a2aaaf32a12b12a7b2397348eee000e2a9bfe41be6fbcb66a9e64499e06549e8b4d7375e34cd3d2c196642e7c28163a8298c060009ef011f282affae784b81673c37afb3e200c31eab59887ecd63155f1667de93daeb41e392bcea81d1657637e1d0e8df774268366fc1e2a3fb4397a3ea2c27aee3af900d7664ebf6b7f3b8e0b9e7d38818e814d29f297aa1e}
\pessHexLine{023f3d0d2ea9669e5a47be281f795ab933ba454b0fa42fa83d925189f7fb6ab4af7f50f61eefd7bb6711c74a853bd57db88df7849b0e0d86ca70c2738919d7d016ed71368bc0ae66e9060e2a9342d8715d8ff8e52ae7ec6c2b19c71cb040f8d6b68b8353dc8850b0d68e409c7039c7202ea972784f0f76d29b8d0ebf667deaf5aa80cf7ea4d56f590c8a955203a3a0a5217727501738e259e811e6cea9cc34a2}
\pessHexLine{217476582da66db3ea734a57637ebeddbc8c98f47df0091201420e59d9232948e56625b6830d69735864aa3ada9f5ab728aad22967b41bafdd032ae2136cbc0c97c1805b30716a535bad4ad10d1794dc44fb1da79315afe7ea687cae9353a75d1946559962e43cde09f7fc1e2970905d551d734f02ae53845dd43534a67721d36d0f3ab7b7d08e5302e8261e961bb457667a59ae06fc88e04e6eff4815c92118}
\pessHexLine{babb617a22d13c5d3b565ace08bcceda87e744b6726b650d123dcdd3961fdbdd4017f7b788fc989c0060c248a8e8bb552c57a8b3e9ad21b2171a92ef4d3f756bf9283f383d1d3aec2e98752fdc056653be55051459ad85a967d538052b47ff4f76deef5c110d8faa94a1279fb540acdfc25583439230eefeba97ee533b232282c09ba3072ec5058bdbe26b22536284d1f463c52b95565252955449c4903370b6}
\pessHexLine{d7fa3503e32f312fd7a6fe549578a599b1a271a8e79529005a68e7661853dc173d1b5c161473d35dd1696a45435c2fd65c8df76c97734cd560117a8b4ac11c34ae3113725882345339c7265423238a52dd88380ac324a37dc799faf5974989fdd3e3dfceadd7b4b9bafe38978b3e8a72a4d9b1e36fae6f69f4a77b6c6c1c5298558845a05c4fe03d0332f4778900dc8c76e1e36d85c1b8c12c08e9213da6f7c7}
\pessHexLine{85c04e6569a503f9cd9e150fb08436ac6d18646cdc4cb729d73ad13eebbcbffdeff5e6f1a7539f85100f6db9561d5da906c1f1ea76139c0ea452bf8a476241ac6daa0eb59a5563e938b07b8d6b13a0dfb1f45f6a081979191a950412d06c39843c13137529facd6ca4453bb024de1fddd451ef535bb46a6f8a6f5c3bca7822bb5c6dbe3d9dcdc0dd0b9f988079aff8a5b0a7b859ee61abb0693b1be548dce9b1}
\pessHexLine{b36842a34adbd86e0a200975876b37a84fcd59170d44b9196c32ed38a8a44272eec51a6554161700559810c529b4f8b3b761f4488df24253f858f45ba15e68c8a24551984e880c8513bd377d2d8449a751a93e8c74856ac372f4bb8a15299b866238665d89e3c85bd1be5b0f74839f323ffd47560c2d6ec4e991a3ac28f04d51f4115d9d62237a856be5cdb4dd429520e7a0f0c28bd7c6d79f629dd7992aa428}
\pessHexLine{b63ebbc8239f6eeb8d11528024397c582beeaf5aa828a156467c682baa82511c345e03985fa69ebf6d0fef4ec51c498d421cd84f5250aca7d7ccf635bcea8f637e451b18c9dc2c0e14b058d14e1084e7aa0f09c02bf11efefa76cddf3fbcffe2a27be6155728fab621a587e2bf27b93386a008b3d227d9bb8a9b30a85d14d9bc696646b573a83a84606f45fdb7f52245681ce7e8cfb5f81b04e5251245527d2d}
\pessHexLine{59393a2f5a04e79cc122d4590d6d6faa0145f90cd7e6ab8bf30879f6dba6f2bc4055390680b14cda36d5c105907621b383e823d78482eef64a9915cd1c2116e177e3eaba1be8f28781e21607219933cf22b421a6d050179d8883570c249901a35d423fb46415b98405fc628ffb2b6777df8b819cdf0a335c212632b6a9165f5381d78eaabfb217eea22a05559c5980c42da63223dd5d6679daca54d5fdf530a7}
\pessHexLine{c614a79e067620a2d98f5bfe82bc29b3b08817e635043f84c823f2b47855086c6e8be08200f4711d7485f4882473b3fffe1f4f0310973e7f9812265c1254b8e336874390d896f88fc88280b35e2af6a28961a7ed9825f543f8562b39da7cede4f573cc3f3cfcfc537b7f229714f51fc3fe1b46650607e79827478367bd8d59ab93e93d948069c4166c2a4699ba2e3adbf58dfb9d78970a3f519c0dae5f7d22bd}
\pessHexLine{7ba5996dd06f56b113f15a580ef6b5550bf0cc2d28787337ee9ddea8d2f7ba13ee99572b564b821f5dcb5bc08a3a3a07c26423a9b4ecad5d8f628c9ea02e838a2c777c62aec243edb0c1bc13efdbb5ce542631442c3845a88ab95031862c9cc0195b398a6b820a9666c7c3f76e6e25329c09d096f62a0cd76435bf84bbd03032396a37218028d2a16f2204e28f081ca2d2e2455f4b9c437b26ea8771a06b053f}
\pessHexLine{3797cda9ec7b0bf4b372fd09761e066ba951d859acb854421049dd4eeb75f2d75c6c424bd918842c336eb1da9a478384bec1158a75cc721f79e56cac0bed2a319ca8b725288e8651642239f84cee3f2c36672b1cdf323fba2397ad0243917957a1b0f59a60cffbe6b426c22c09ebb08af72cbe5d7469e873621c4d99cf4ccfaa0cf529b44ca7d7c2c77a73727f0d3a7f897a69fe2dec318423b11c4fca32c10b}
\pessHexLine{5dad5466a131d7aeb2fa6163ef80d9a31c3aeeda93facc5a3b5777c4e7701f0fca4ee6ba1ab39a4cf6a37820b86ab4f26bc9478bf74c95f132b105abb58a87ea40c2d9a2118a26f7354985cb701ce87c38997a08d8b177c427441713ee0d3b37d4941a1d44ad46142d51f52d3ee97f87450cc5687ba04f27f6f2baa82faa78aa9423be6fb9d91594d84aa38d83f384650ad6e7d45a8375aa9ed11b4e42f55db5}
\pessHexLine{43976df75eee85f49c98408caebb151b77bc96de13545cc430edeae2415960c269018ba390bd8552b5fb45165742a9f54ab2f95f6fdf7106f8a2ea1652d4167fb22e34c6a0b81d64e90e8f1543e10a5f9c044152adaaad1c2420c0886942047d96722fe21f1fde3efcfcc3a95a311ef03d707a25aa105454c92a56acd5276d7aabd2a13fbaab3e621faa5cae3d8c8d46573041e3762fe0e5ee706d6b25a8586c}
\pessHexLine{5ff56aa77ee8f447277cc00e64a8142aed788e7320bb0c29373f97ed55e8c65f3b933ff79bbce07d82b31d80321820e734d3e9876ec63b905be81075ad4c3dd310759971d167ba6d6c7aade4abf29a90cf8f92f2a16437b9d9dcb8b764ae59f52fdcaf2a9bf3fbb51913254ab0801b98a5bf8bac5c14577b4dcccb4c20ae5c997bee5d5b1b1141e5f2e3bcc39ac42eb15c9c29c587888daa567413d6e736c268}
\pessHexLine{999bf9aadff9fdf7bf3bc901aa1120beb48a2a6e0edc87cdc9bd60679cd426e047e1d657bf6ac6262c5ed12e84e2cc1790c6a776ac377f3d7c201fdfa2c1f5d59340c09f546ede3c6b45d30aaaa219c98ba420689b5cebee58594a6f68b6d16f87825accc242a6302db04264b917eef35ef90847dc35f528ef99fdd233b59f4f4fd78440765b554b94aed33e53132e470fdb053f1cf63c29e91d2b0f0ba58b17}
\pessHexLine{cd217822f2d7f469d60b13e0af7d8a1b6f06e26f690c4c33a05a8fb49d88ba5865f1aaf8fa5034cdd1896354e2a211760fa9658ff55eb4f157bf998fbdad6ff86b8fefde3dfeed34d7748ea53c2a70db18f177d341702d87a98de9b4465b51925b6205da191608a2e5125674ca74a6a57fc2337dd4d438397fc26ea4089088228ba1d21e2514b957b32e81c330b6aae2735abb7d291b619ea1ada42210c40ff2}
\pessHexLine{3fe1918e29a69361f43054ac9af109ed3f2f98e0c9109961830650a0a2b295abd393cd434f7fb4ac1a65767de1a6e4950ff4878777effff1d56567b215e9d9b1c4c1f9bede8617eed5476ab814146652451ab4acdbccb894b75e1a260a640501e7157fe3d33c37d88d51c9d447a4d30cb20e42c96baae48beb46a54dc3357c1075d546d7e34d61004c014511e8b01e2f9c3bbdf279b0c6f8f64d1be7cd4a42e7}
\pessHexLine{6221c5e1c9e15de8ca31dad1023e5a3398d3d3448d7b7c2c5b1c2fc02168845b58836aefbb7fcad37c75fcb5935b7e914a1b0c630c2e63a6874391f2cd311e6ae8cd68cc51da49d34b37b8743366d8f18574fd57ef7bfef5fb9fd64952542ad68a38a6fa0e934d7734b15787019eea3aa651c7f4e1ee49cb0c49313c5493c5a53cbc60f8f0ca07f98f0ffde13dbdfd176e8d083445c1086d6251508702c1b015}
\pessHexLine{23a9949a31aa9942967d7384b33077eb620311eb6d3110f34267d02b1fe7bbc504df79cb47411e886972da74267031346c71f5dfa2fdc36843bb49cb9fb8a4354a37aba3366e66f52ca8f8eb9fe5199c16fbd0fbc74078348b11b65bc642a08de0578c8cb625378e123f54be5242fa15fd0b6eaaebaffe48dfffad9dc8e9164e1a773eb4d427d7461dbd3081f769507fdc488fa3f897ab49ebd0d3448164b862}
\pessHexLine{1d4d82bff621fef3e1dd7abea9add516b27b625697b92bab42f38396c7b5f4767699b409472144c3946e592aecd61f5608814df5ab9f4638ebab431250fff8ff39e9c48cb969c98ea4ff7287b4b5050e1b6c0cb49d998611e3a9939bc8427d32114b089102bf8c59a5fdd607fa5ca74ebf59789a44c1ebd38cdd04605dc3024f99cee953aa9c72f8644c6bc625241497d631470c4269b6fefa527ef950a72f4a}
\pessHexLine{988159f1a0b7c26863c59d5c6591d3139bf7c06c6563ce4a93a30a87a72484b5436eaae72ff538fea2673aa473ce9b3df5fb85ebb5b55b47a2e230bee0fe338ad36c7a82e99511240c486709c8da9ce9a38965aedaf5627fd3037d2ee8fff5e1edf9b0f26cb647a186349176b608ffa337973c3e5246c456c555e405ade232b318be577e1c4bf8554960d8fecf7dacafbe6e6fc77af3e6424cb88bcfaed496f6}
\pessHexLine{7f30fbf0479b60c790c5682a1ad0394ee700f842f2da7c4dfbd2563138ae12c63ff9199fddc6a2e54f8642ff9ac3c1d5901e8d4c8a4d64c43c08561b113986b24146737abd6ff27934fe9ff0784ca2ff659d9da52323b0b40dcd76bef4d8fba176a33293ba5706630e1c596491dddc98e95c0c3562a3c1f5ea6f7b65fffe765d5f709cd84fe5eec92d793e843f2d03ac0c02eae575b1a32c74d2443b981264c3}
\pessHexLine{4ceca1862f1617d77fce93fda9fde3f1c309f22f252136e49c170ea261071944a650f2b27873d22be1857fe961e39e310b6f6e2e7912b65dffa487faf38737ef1f2e5137edb2aea57618b78bd1f724eca40c5a6dc2ba433052f056a88e1b5fd580c404b9ea94d61d9aad29fe731eed05bb899cb4d9541695c8d7549edd08e5198af331e7cff1ffe21d72f715863eb85eaa188b9d7477bdd0f3f0ab9eebfb0ffd}
\pessHexLine{e9539e0c1159258be5cb404d5950b7b988cd76d792b2050f888def94d09e61142fa0b293b0ae17d19d3ee4dfb6f44f4bd0a8859b94e44cdae8846336b6b76ab1d1f66338cfe1238ae2459986f9f722988cea2db3e9cdbbdff420cf32421ff8d06e323b9a94b8fdd62c00250ad26826d63b11f47579ada07f021360e1ae80b044f45b55fa173ecd65676a179ce6e65a40c9d2053004e552429a46fcb58af3333e}
\pessHexLine{c3ba2e18d50af9ebb99ce54c22d4f492b1d4cbe179037fd603bcf9eab956f5cc3de8477ad3150cc4aa68b957e56d1aaebbc321b2abee3ae3a7d60dce4c6387c174ab10f8aba1e50b8ff0d5efe67f3d3e9ce04a83f193b7a9b13668a46999183be365ae455251f14aa28ca5135fdf4430ca330c6c8eeed2dffe282fec686f968dbe2cabd511f6d49e15873595f98fa88d83a0195a1469ab666d6eba55f6dc717c}
\pessHexLine{13131390bfe1a1be5def7efcf0febcea8b6ba13de572f7cea3338c1e4bd7577339bb2a3e3642c0c213d1a8d43c4d27596522332e2770607ef1e35cde662269ded750a2ed418022d55ab9aa19c7e18172ff8acc0efac8f1aeb6af525f418855db46b05739ef173cc0cf5fbda8ff6d94367af4384be9cba3f4e94cc84c56f5cc64525215d5cf76f44ba1c35ab651728b8c9a09a3cdfa4b9fe023903eaece5e7ea2}
\pessHexLine{e45b09d683921349954e8db5ab4105096939a53cc1c5a98ddd90f5440d9eee375419b0326bbff1893eb57a9c5c5932713f71181acec6b8772859402bd3827d88341e93795a2e3818b7350f87561571e1a2987a9ebfe9810ea993f727295fb0d808e4a9bca155213078f40969930856688f709d514cc621765ad4ab2c0eaab87dce81a3ce6ffb60cf5cab6bccd8b226e44fe8fc302e1850541818c7d4adcd3338}
\pessHexLine{e759d58f204c3871cc5101473962efe47edbd33c23d322643d6781aca62fb17dc769a709784ee361a76dd7cc54b37308627816350e256295ca8b4974ed373dce7112f4ddfaebc3cfef4fb6f83eb428945cb9f9d6eb724a69ad5bb7f45e963ecea183170cfdb5aa51231f427509372bf1cab4d66f7aa4e7de4f6238746084632658794ceb23244741f25b05bb7af40d058bb77846c48f03bd7c7a262d8d0d2f5c}
\pessHexLine{dfde7a9c678bd76f055b8aa85731e95b77cd44448ee2ea8293ca2d58916350bac79c75cdd18216bbb18d93baf4cbf6f6f10a9e3d42718186c1ba4b0e9ece83945a0bc46d5c4c7a1b13466e81be2d8b445f16172c28c5d0365d7fd912f9fe8146e5636108b6bc3f97bc51fe44537e4fba66b194e968a5a92eeac7ae9c6a881483a59c6c90a19acd70bc992c375abf74eb9c1da60821e2185a48b36e45d7919ec7}
\pessHexLine{bc632eeef116ca140dc3052186e5c38e0253b64c2d15e3c4c8f72f8efc625a15839e4e951eedd2a0954076af19c8ef063abe41a02d55dc152b1353bdd08c85723d769361d55ffe14c7cdd5890067b5b4b907b1f8c6408511e5f70139dcd07bc72f4f9ccdab0c45e4a336872643798b4176e513fbcbe33f5b8b3be93bf4b6fa14f0702054d0eb584640bdd386a3ac3463d647716697b990e236d878363dc230e1}
\pessHexLine{973fc2b304be70dfd06ba65b440b1d471ecefbc2d1d92a5416857f6a40e47877ec7c6b9c1383a85631a4dbbf622d5c49938dd9c02904240838951490f043586b8b2d2fbcd95a4748b4861e11509efe3089d33bf13eccf8da57f16febcc6549dca0094b59d525fa5e7b4f6d6d4a99fe37d2dc1c8a8dcd0c3d49a05b562c142c12441b6a7deda9ca951b024600d33462682e153feda20109a72c8b3cc2e0ee0bb1}
\pessHexLine{24c19d3d124eef4a081105be89da4ae8bf2afa339a608d5745b0d570bf9798c1dc05b7be828d8ed25d4151b7d16ea95a1bbd13282e4acd61e85de49706c45ff514dc679ff07c841220f6abbb821bb9e17c14df6a46babbb2b53e87100c4e57c631cca5841cb812d0c75b76fcba6778b61be92714d217eeb5c2df85158f2d4e3ba41666a4eb082367068d62b30e6139e017f389e894c45ff718cf41cc98c204a5}
\pessHexLine{90fca8cc434b3f20e9486f7499d1084ee8cdd788f68d77484d8a6b8a70d2fc11d22ebfee399e43851d8717238a5c8bbbc1f9f1521ec88701511409c966f7c1bdb948bdb04ca3d7cc25117a95f8f592c3c5ab9ee3ac0d796dd11f215afdf084a7e142c303e3532d8baa15c2b8b090433dec33b7c2764eb186b2e716a11b7708dabb63216a4f8cf1f8e12d663e5f7df3df6743372d21f4b1ac33989429536fc194}
\pessHexLine{51f47fabc858d30365e898be0e33a81b5c8ececbf6ae7289f48bc3ffdbc389354c8b917e3734e66b194e1448086ca6e43306ea093dc36c6b8b987015d4eb7a47a17ff154ca28f91747ffc4d7bf7d3c391cc44c40801a2b216181ec1303bf6bc43626ef586c5e492b3b7100ac4d06a3c60e3b5ccc1ef6dd34f5c2537cffc3a90b3a8219d5a21e3df4de5d45522e0a1e0058958bb2c7787a0da7dc18aa1e50257b}
\pessHexLine{8d804c21c46cdbd785ffec1af7d5c1d34f26ba0756f208f7c5841a2ffa0a4dff250025f4ba04c784ec4be716c562cbd79bd7f6f57a174256ed1747fff7776d9cb6e78aa074db04c7551d843ff5be99938acceff58c8db8a8d53c9ad3b9434ef4ed3a5c2eb6c1ec22fcbaf0479b7e3b73619a4345019f432d3740b9769c7882a048c188ba2b3686cab84ed05e63eb50ba4662d8771516a5f65ffa20ffbbbdf970}
\pessHexLine{e278c1fd6c181b3b61d116831537a7af2ea3b569662f06e1e229ca64aaaa166f81794381a72d94575e19fd893b3daf0b2a8342cad10a6c70d2aada1cbd1748194c19e97b6760b2abdd255c655b12825e58f1e905547fb745e653f83fac9fdefff0947fbe662b7ce1b45df41e1139559a56b40e2bc279ca0c913b74a55c1c0d8b1e01df44fd53569b4385a30229b7b2c22f0afff79f4ea6e013a3f4db58e1f146}
\pessHexLine{9b94d0f2b249992820c42dd4da680b2a4f33b782917deabfbc2014a713d1bd2e30c8f0a2bf6db75e95e0b3d52ff38c8cd6c405792a465840808f2671b679ceb36a5b2ce34211668bca4ebebb9e7f41e0f3ed2e641bf447d5c0cd3f2d194a749bf6f7948db67856e6ab49b9353908ecd227b0be62398a187bbc478cce027f5a65fff3d4a843a1d13f2d42dfdb6001ba71af62e453f80b9bed549c53c1716d711e}
\pessHexLine{ba23e6cd5c263b1540dfc32f88ff1c76d0bba4e289c02336a94a2e825c495967713a8a1d1ea6bc9497d091e274d3472eb246c21b7ec45f139ccbd8c7b76784446fbb20872648617df2821dd38e8a8db20a8d98b1e782d68d88d48db0097e2c5918a1878588782ebfee31ae1c8dc68c282c923eb4927623ce938f9e773d4cc8da98876208c75c349e736ded2854a6eb5db55ff5247f78687f45d1e0cb53889955}
\pessHexLine{adcbed84b772aa7449bbe1b5d829c74edb530bd320a3541942ec53c01190989e66c4dcaf7a8a970ecb975b021eaa2d0d776295b721286e16ded7aa7c782ea820382651626e186033dc303d3eb6dcddfd925df9bfde3ebc3f9da3322ba09405f155b6b102e50bb1d0a10ce56866b2017fb3155479b3f851b5a135540738c61ea1f95f1efa194f6a7419731a351af778a8688f3099d0d7df18e2a51377094c0838}
\pessHexLine{931ee2688e7970eebdb8fa6abfe2115efc0846f917b50c8c2a453eb449e86175183d08058a506ab938642f379e97dd0d7c13b466b4778bb2eaaf788ccb31528fbb5ec62b733318d1b05846744ba94b4c56345e0fe869a9f5424e875a849683184dcd9e899757d6a3a72bd7af2e7bce55cd2d87b83d4646f8110eb74b1502257c36c7f211d1cf8e3f62190a5846d64aec1c6d91bd7f4df0afbef9b1af79d6ed4c}
\pessHexLine{af1ef5a157b1f19573145fa3211b194dfa4392402b9af53b7b48325838efc9f15ec9691bffdb1ee3d9e28c5538b1b9797810b62040da950d564a19e56c275a98d192345c743251290a79189e54eda2ecef7547dd7d9caf5f9060e2462422b23baacd2448a104813511693bb308a215876cb1d8920c7f7db15890c26f4a22fc84dff848cfd26835a289310c461cebe839e9ebac23e06cbed0e01ced21196494bf}
\pessHexLine{5ddb58ec94c908aa3866ecf1373ecff393f038923235133e6ed37fe93901ef5ab94a7553fb65e859852c609e3e0b7bc68d6e95f05e68fa337fddf3fcffb59d5b8f5d47929ddfe75710fd6e30ef9747b961d96d0f3d1a490d18180c84bcb60a289142916cb760cc7f9ff5ed22c553a74a64d5291a0d74b7c4cb8eda3b3362adcc88b5be5fd71c819eae64f4b02cfadde2555a38cade425a6de15ac1dd80b69469}
\pessHexLine{2296d9230ecbc0a3188888354ac22bd52fb532fc411c3fac73430b44824341477b062c743c16520292612298ac0a8bf36a1e2b602e239e692ad6162d542144dfe25357703f691bc8b9aaa267aea6ccf482d48989e68617410e87caf69e93bbe93905ef99fd2842e074a0e08f1c9f96cf1ea0568d7ae5dc8637bb3cb55f763668bf764e30aab60c862f7d84dba9e586028130d0c296c1ba47169657ede66f57a7}
\pessHexLine{fba170a6d184b0b068b37a329c9ebe0d633115f51c836f9537eb5b8d3879dba6a587f86554be7b6c3d3b83d7415f1007b182ff0cfa8cda1e7a824a89ca2b172d018d98ad1d91955c71855382e8c213e2ddb93f326b7e20b1771f5d42374e9b4959527fa58fd6788e94f09dedfb18eac1b851f960b431832a8c4b65a28ab74afb7277f8d9a3ef636b93cc9ac8b12dcc89e1172e6805fb5c441645b2267e1cad6d}
\pessHexLine{26a9adf3027a4d49dc345e4117fe7cdce3ef1daa2765f7a25a7de854a0bde90d7ad1fa810566b488bad7468b63e99398b64bea41fcca968aa43f0dac8f7bec21da7646e1224d3722c3dab582e536b6d20e7541112b21c668438f21093baca1cdcd383a03cd4bcbf9387536e1294ffe645b7372b66ee00702accc5df5841b4232588dba1077a1d3dc72353c18dce4eed51e565a91e61455f2f694c77f77ba9b6d}
\pessHexLine{d25bd58bb6ca961db3151c0d7d41c3b2eb07de3e4da624b4a890264301117ff33ce8fe10a2796432f971bd7e7b5a4bf4f72a097615d52ae6c81546c5572d6b0927ee16a2d8b288b2a08716043e7675a278a38a483f7579ca43cfbe3396662a9d31c78a1b8a63acc0ef645de774c234a62cf9e625ea395d8b5da9442cb731a4a2f4959ef4e83faf9b7757fbeaf43b731e0a2dd3df5d630d0287fabe916167b1d3}
\pessHexLine{a485eeb9388e33efdc499c22b856e45d1f1d4189a7fde4afd63b81851303c8ecd0bff0b6a5b07a67d659ec10353e047d454b9a1d48432f97b4d976af7c99da54541722a58f5d651f70f879b75b42215e001c9f6765ebd530bc4bb622eb8dc19cf65da38495b01b763b5d9cc5a08edb072260eb9287df039e62e3c24785361355cfe8db8e7ab4f2e8728686c71a444bc41999c61623526ed30641bf4da97fec55}
\pessHexLine{9f13c4ed91d5a7f7b18562f4f60b7748e28a42fd580b062dd075581d6f18f3407ca2601bafd21e1bce917eb751477f56280f98e7147c48bbd67db0a579ef36b6040da3d7ea6fcd57383ba1b9c198da92e5f679c69a3b1289ebb2cf733ba0797ab76b3ace78be8aa9945c0fb34ac6f6a32800e2f2865118bc3df78a59f5de33da4d6382b766c767c4f0f2d5d59c2727d9c98d2656427f59467072715534c5e055}
\pessHexLine{1d32937cca85c8178c5ab86d6976a255077114871a8f4d519f0b4510e8ddcd893d7dd90961460c6570bea6e57a19813c577036c5c6d872efaa4ca2aae50d324cccbaa0205dc5adeb7322faee66ed935060f1744178bf83117fbc1578f74cfad1b36ec40814ced6f6caae14251b7c09b4c7f0ec9ba1e4e78772fe72b2f6d252cd18c7cd6c417b79e30f20728fa66d1bca9e4918584524d28de70d4666dadffac4}
\pessHexLine{6208fd3911fdf07e9fbe9cbd8d6a9545a0464945dbc4d5b1fbf66bb428c6b0cb662b15a5bee20f79cd1a4420550ecb9e4250e6f9a19cbf1c529e1157480231aecd2c80dc9716b8c09a47712a45c10a17c60e534c92338fa502c4d5a9e8547ddeb63accb93fa10d55b99ad15a34288209be6983d7e6d19447fdb61c7d23ca430d2724d4566c48c1ddce05a51c2e8ae4c1b352fded5a2a22b2dd587a860ce7b1c2}
\pessHexLine{23d61c568c22fda9e0dc659dc88e8fa8a288df8421f4a035332edb4dff2c7c7962b2c1e12792af8b3e86823e1b6eefd93601b116f43e589f34f96a1f61e811a06f4acf8243dbdb8b22b8d74e13b98bed45b00e323d8408f08633612f6d1adc6731b86f1311b4bc44873c537d95de3b5bc76897bd87fb7c03c1e5c3baaa22d18a1f58622bfb2406a41c925d1536cb5826d616fc14bd573112160715619bf1bc30}
\pessHexLine{ee9fbe70616831c3131ef59dde3ed07f8d48a279861a51acf55db98e2613ad60bd14add9c0fd5d5fa13f339ef3d63ba6fe95d2c57bb688b6564d12f9be15bccc46c580e3c274d06c2fecbeb163ed8811d526d032f2735fcfab366ede9c340216ac58058eb56c6d44b380c9723711b68d4611cc368a500b5d570b03f07a5cb04e21ab36bf387bf607d13c3427dc774a261e7b052bcf588406d01113839c133c83}
\pessHexLine{905ee484b1644416dd54922b283ca0e160da7303797926a4529426d6314f51365242a2335191eda9dcdbf1b04887eef5766662e16157459560c6cc2b0bc33d3b9e0746f0b96bd92eb7deea2c82b22ac023145e890026dacab92045a484d7ba484654364cd32bdb09ffe9f75e18d2be7a7d76a040e1118482377665983cb6f89596b5d8a43322fc5ccf38346c182aefee5075e4fc46eba608e23c338e8700efd4}
\pessHexLine{46c9829aa2ba5ef5d106aca7c50753386e404a705550986b89a39ae750c588b0d99a34bd5db6c56f25214fed86f59a5163d41e510540f824d151d72cdeed136b34c569cb0c7a632b0521d1be36de52117febf248d8cd24f73773de9c1a4bcd2ce8232634e1beb92f6c62550d5496956095695a984b9b09a86ba6feadf8a04b4dc04f282f77f3d92981bfbc3e15e05f6b71f7b0982a46da87f60b141e9037a81e}
\pessHexLine{0f77b393b188bc37717c014abc2a3ae71d1c447cee41bfb761bd7df9ea9bbf8adecce354ffe57fbf9aafd76f0221df5e5ffd7ae2d041f1465d218686d49872e92a46985094272260d794f08b56aaf7abd69c97a50f9ea151cfb9d4332239bc5f6eaede9ece8da0c86f90992557ecce59804087ed39c5b84768879b37523438fab4283460aadfbb733624c6fe55a279f949bae884990ac7d7439e367a33329e9e}
\pessHexLine{2b202839a2f0074d53983714c3391816535669ce36e35dd4f275f6eb047657b64301a443bb736165d7fd1612b05800a3de84d3817043d7e2d29acdda49736b2b61301dc87ada295f27a6fb596436d4285583d17e4e66f65426ea999c550957e5819118c2c5593572ebff37fccdc459adf5ce2cf7ccb8aeef66595f502e71e8e50e95b988b0b832ccde79d37fc4715311218b66e3438350c2c08c434b501966b6}
\pessHexLine{e72cf0b3e961fafd661a55896acd829093f2aba88645799bae69f06655aeb534210c54cd45df68e88e9ebb8d6744f2eacd7c7fdd6efe65efb7ebd458cad96e8417add7aec774c0a34707aa4bdca3f1858a18901271ec6daa40330b2eb4d9f0c2f4cf7935df5dfdfdcdbb3b89c81a432f2a1df4d559061bcd1c62a82a447d8ca2580372234c9b1ccd7166281f0afe358170f790d2f6e3837948fe714fda559ade}
\pessHexLine{c3163953f61fd5d0c0a5baa4e716cf4db1cf83db155234e26c51a9c125c698cd3382b92bedb4ad8210f1324900d22c7d9d4c1b2f02b3a444247c07532775350e4b9bd66cc4d951f919d5a9f0dc40cecb452c0ce4f67418588fa802b57d69989ce1aa324a53e64999110395addef6163fd95aca2808e455e7b3e3394b81c1875699caca9681541a7c23c751dc8d389c83e3eaa5e84d24259cc2bcaa70c4b2592b}
\pessHexLine{baf5f9eceff4f26c477525bea39f4cdf631983c7c3c8cab603bc8beccae2fe64b78d23b0524f13fe4dadb9d091559a179589fff1fd0fbfcba6fde5f53833c713655d3e05ce36449999bf08c86fe6e66dc1d8cc47329f8b8a75376118e13b7d2ea5e23c1b67691747747335ffb6ee0928442d1f2f7c51ada0065ea703db26087417d604505aacc28477444e568d42e30d41c0aa3cd43fdf18f68868ee49710bd4}
\pessHexLine{3b6f53715d5f0a4701517d2334d782f8e3d1971e043b44e38430569e8ee67dd1a8be950c5a8acf0ce77ede39aeba84719577fbad74c31c3119d5c615a7202e533e590fd657d49bc319631655572794aeac3cc2a501fdb9dd9c9c39eb1171e0ccce0266b84650b4c7d9bcd8a4c208a65600b8964b5dc387da70cd74b4f408b67fe14ee48b517c78392702127d8b370f6d6925d8c315bd7b1a26f32e0c226efc1f}
\pessHexLine{f0b29fca41220842af41df4dd9490bec4294f3299807c653b10e9e98f324e1549743737c0a2a0366d7cad3d1e8ad182ba8e8441ad08662440ff32b84919f17cffd25a3053998f1b2937989b5b66260c2cdd4ac5ab0bcedc362738adc9d3ea92a48396c1f04355c11c3785e3c3fbc5bbf9ef843052e9238166ba31f733d5ecf51696a9c11aa424ecebf19278ea4e8b4f5a698bcd18ed7877c662818409fa59b51}
\pessHexLine{ad820928efeaeb7827ac37332a3b0d11f71094fbbcea98b061aea2bd2d652efcec585dc0c8e67c7140f761680f870dea2a4d5f6722bf9b9d009ed64ff4da6355a401c03c33927fa6087b311fe3f731ab576aba3c947bda9a0f140944461282615e2fab724fe063856657ab002aaddc7a97d504e1b345af6840a8ba20072b4462fe7f04f790f29c9b4e44a66a9d0544b904798670fc4c988fa5445f71a64f7214}
\pessHexLine{25f32e8c9db292523738e9e96b8eaf10e6035f768c9dec2c884707ec67941bb5c83a078d4e3928590770364d65a6ed213a3890a4b8359c9a3ecd4ba33a946dce6580b480b5a5226df57d63f863624d4adb4a3e463b2f196b443dbad214fe2b215651d9e205707b1394db1717d8df3fdbfd8499bd725f1464f7163ff96e5badd45787bb403019f9a6442b4b459d8e69318ffd2b5d46476bc7a521fdcf3757afef}
\pessHexLine{471391c6de69899b262e987a622a30a1c9cf245044902f2d762458ae9669fc6838a2215b34d7c5b5eda314d1a752bff4785a37aad64f9a7428462d6e0cb595c88762185dcc6b23f6e306f2a01e13eca9645a771af6b9811ca7609fd2d3b4a11f5e7e367bc4f595a2d7387c5e4247aed92b05086c849d3c1e983b1ec2de7b6d7c464379763467b8de149f8a9d91c131ccded3d42eae2c97827949a9b30f0e7d10}
\pessHexLine{0752011197de36859192c79b683e3b9c0792cf822927d5da7c7493a20ecec896e022b695b86318c4c6adf65c755abf5437a6cd770f48e75d1ad2f76bbcbfb9e180f470303b61622be92f0f6b35ad54e59a5d22929f3e3a4c738cf70ee17be19496b5d35cd6aeabf4053a86e63f2f93f1c578de1e63c8f78fc9842c4495b308d6c67e61a61e0a8b955bf025e24195dd061f286d78d5978412cb2c1555c8e5577c}
\pessHexLine{7e5077d711725e095d7c6fb2172f6ea889b882de2ff0d189948a0e62f26a4514db0c22b09c8092af4cf5e1f9f1dccf40b426aa7cd655f08dd097883564432a100f720929d5ea6cd2f6aac2b518a639baf28352c08c4271cf8fe90e68b387b176f686ac88c6ca603e697185174a1105e831f868bb0bfa5a96314d91a226ccbfd2b2a95ebcf37ff8f5fae4407cf92d6cc1b55014edd0d76926af2e8e6ef288f477}
\pessHexLine{66bd916d9220647134290c7d433143c59955312e5ecd7795ea3fb5326fce9d12e38881a3b1eaf861b7ca7651be296b30c1d294a086e368916e8a247ac4945baa5f1075f8a3707efcf17f9df130ed5611bf10691ef7889cd8b5bbaa81e08f307337fde80ae5f88301a316bbd926b6644249aa5d97ad94230a61b135debd3ebd1a51826b5a005d887a965218dc158846f642fbd7d27dddb16116ae289cd65bfaf6}
\pessHexLine{d852b5372c8adaa5b1dcddcff8d11b40ea9c768852d8d666355de5b1c4dd0f3bb09e397332a19ac6c9262c100f632e20c3b8348a335e9107d2844cb16cbf051b3ac7e9298a4178fa03d3314dcefd34c3dd489d0b056acb73f06315efbe388c37a35d7f7336e1d698e83cdadf725b1ecc1097d0f021b62642e3720a9dae30e3134d4766daaafa2486b630842d97c6f22f7f5f37fbfac491d839658c95f3c2d211}
\pessHexLine{53a7c9856f5b59b570fb29a4d9a3efb79db24e8903f32a518d166c08a58f6707c2adef3cfd4a8d7376d53aa52ee5d6863cad36aa808561f053a5d18c804f8b513273b4afafcae06f605e333c64b0fbc880cee3287d19d702fdac22c828e9d2e02a426a51e219590b8551b3651d2f4674ca8b45ab04709f295ee32f8fe31cc304c45ff0ed43ad63cc8d330c2772993170d08b96a9b1a27a5ab482c26b39ea0fa2}
\pessHexLine{002a08b95dbc6e7f78dfdf61827c67dd6a29621858a3c080e866980e67312539bd86d91716b380ab3591ad48392d3751fcda5a31311b73692c7f7d3dce7c89c4ae8dc270aa6db41b63f6519c0f3820358c5d844b448aeb3193b8e614fcf4c6f8ad7d8da248bb38b5fd1fdaa17f6e579fde89d800439201d70d46987094c0b2e0902851c9c96b2ab9e2f85b948749ae5aadccad8bf0b67dd979c5c7487e78d7fe}
\pessHexLine{76b2547247484884df7aec6e6a824e0ba229912e8ca2b5578efe45616e925c155ed15b6947ab87d0f8534239f46c8506c66dc3c63763bcffe5fd356df91f6ff53e0e181f319e48953a939ae3745860781c07b4e3c82d49a948ff42af25fa1cc5fdf5058bb382749c8569ed5356ebd70df1e68e28a42a928ab2134e72a8990e372aa2383d4e2f80d9b4b946acade14b85dd4e169a5055d38618d87ffbf45563bb}
\pessHexLine{3d23f8eefddb9fe79bfffb69b535d8495e0bc2e28bf57b8aebed3251f96b6d0c01612d7806e695be7bdd6eaf12e956ac491ffc49c8ef8b317e1c7b39598056c46170ccbdad9edaa34be25d733270381036b361fb6c6a8a02f462f146b93283eb876d8cb87dcde88ebb9ebb8bcfd4d08c388e8240ff95068e5544036d811bcec6ba6476d75ab02a1a24487e8b6884e5fdca5f757ffc70a4f9338c12aa92586694}
\pessHexLine{960b3a6a4f1a8a50a410e93cf1b20531346609fe8b55338b5ee7a0350aaf47e3bf6a80775e5daaeee00ec34c83a5292ac6d0a0d8aa323da6bc236b3f272f5e5f15e2f22a8231623666f5fddb578fec019286381fbd50a10b4f4eacfd72a42afaa5dde15bc9b18feab396a50d59d568476516fdbe2d582364f8f5dfde0912f779e97b094aa06f8be4bd3e99180a655c342e17a14cfd23eafc7994433a939621d1}
\pessHexLine{4ced6c131fbb6dfff5db1f5fdeb3de36abae6a272358e9f007cb26cd8198b80873529ac58cb8bb12f049c152c7cd3d56530cfa132253173cfb011893ad18bdf3361af1a12c2cd5db982a3ff02527685b8572e81618c297637092ad2f74cc2bf7aa37669f10c5abf6eee7f54bbba3a9a585196c15aaf69551218361614c416b5440492b19c95fe556a578d54d84e2f36a1b2932b07148e6b2c723dcfdfd12d63d}
\pessHexLine{39b50b8292fae29d515be7b9435611c1dfb409c808d398248cafb745032887f7ca577ec7c3e87a72137e61248728e7b7c2736f4ef2b5ca08461e0be970e1db70742c449c821490594689310f8ffedec0e8d86f21ad8c1dcad4aacd8fa666c472eed12e20d9841ea3713466f939d3b062c04c214ee15751e5d8b42819a912f29df4024da74a372a03a24f7ff24709e8b39902ef79d129c6dceaa1ce8ee821f613}
\pessHexLine{6b75bcacb547ba1001a661d83b4fc4cd631d41bf802493797a1c7f797d773de8517a82ab1539f4a81ae9c271bfcfe09ec7a2b4a34a9b7193f36928946813c7877825b7f4e85ea7fb11fcc11b49aee3fc9a8418a2e16aada4191c9d0e0d575ced13fccf19471657a72919f954150553ac4dd6f6cbe3390bc4d526aa4565c64aa320a0bbad9e8150eb16e9dbd92119aa781841a82ae7a2a92dd3558e9b5cbb3c90}
\pessHexLine{07eef8b19146e99983bf3d5193476f2c6f3ec3d07e2d474b588bb996d19c80fff2162bf2197007b14f8fe5ec6560a06d10fdf37618faf150991678ae58582ffdd4a3442f8c8024a7d12a4d3e383ad166600ed05db04eefbf0434fe849194a1d12ad64a35eeb09cddf87d1514395072642629a04c585c28316795397d2921d5fa8418eeab76fa64a81262e4ce4c715c2b523ef50e54f23132a0ef2e744ef64229}
\pessHexLine{1e5327bc531312abda577eaf273cfc169a9d189c59c406b509a66a416796052fdfa4c7163d598bd133f12c5e2cbc3b04326a2f0dddd6c834aa6b4f7ef28799a3f3e18951958fcd5e7d2a038894842d3826bee77d101369d338a60c2722b57aac508ec8bfa82853f7da188fbeb33c89e3e1042198c79541add8420bc7b743216e0ed5b1c81db93e109960568cb494c055625545c553a6d1f27d34cc3a89e39f57}
\pessHexLine{43cce3fc85282b698f25dfcddcc2f54a3ea96239a17862501931a5b7cee99682324c803226a732a2ff28f82765ce0f819ca74a343b0cdab1261863d17316eeec02e70b7772e19735b00a9b4cd56cc11ead9b81d59a8d82f2fe8295f1bfdf20e57b3e171701924208fa59ab30848af89e660fcf6d2c93117a29daba485a1fb76d7673c16d36b25e4189ede9611c60e22c8a1d5a17b3638c5fc571043aeec59183}
\pessHexLine{d62a528481e6a4b2176e9a33e1f5a605d3dbe16ca37c56c20551dc97f6cdc66baf06120469b916d5072dd508980c1b01afce1150b1c2dd6e6b71c0eff3d8895ea879c19bf874d3773256540c36d92aeb5c5bf9a12d0009df2aa5e8aa8b57fa84921b72ada15a8e2df340e154ebc5857c4910f7dab9a39b45ecdaa78619725894d2a907f4bdb41b989229d1890d53ba444594ca471af43c2990eadc2531dc8535}
\pessHexLine{7eeb5da368d11b479169382fb86d2c944b9036e1bd2188139bd0aef2f60a218e4c1d576ddb73948b23b8d7bea8a2ad92e8517da08846cec36880d3e35354314fd8059b3815d8f642815a088239d8d8e088bd2e0fe4bc84b715b752a2414becf0a204ad74c3d161c98daefaae32ae3d622d0d62609b50985624ebbb0bf2f78fedeafa3c69d2f8c634e28ac69bb85b61bead26b13357856182182872fb6b09ed1c}
\pessHexLine{cd7a89b6faecc5165bf69f6f36f9ebbbabeb97fff5cd9bebdffb5cee598471589016d0084f8c9aa392367ca76aad6e45d03726c1dedba6076a1b8fcdf088704d28c7ebfae2e33f69993e744558b054b72b239ccab576cce86305230ab8f10e44d56e46b42a4244b821d9c332c236c3b9fffaf2d38f56a37f9c38c7ea81fa2bb4d045e395f88730751c871d555b38fc1aa79f144dc9c19131aae35ee4bc3250fc}
\pessHexLine{05df9de381df5ebdfeeee43e4775cde90709f4ea76ebbbf36d35d1f8b696e80ad33896a611e1638e0a397e40f5c071012a58f3f9c1e493e77d402877d5c473d9336b7f57665644575a1d5d8925053d4631e5aa2ac4ace9d64f2be496950c918cb348298b61b60b9efdf29b5f7f5d27fd15156260b5b7bb3069d2062f39e0ee8ccd40c77ea3dba858c4a1b82caefaaab6aa7eef954bde22569784f05dbb3a11fe}
\pessHexLine{51ae750289de0cee3419be305ef8b356d841f30c1cad545b9d1c6a68a9efb0b911561a5afa6ff7f800ee9d2ba009dd5b9cc8abad8a32e246195b4f31fae1f5398af299106937be642aaeca0e6202338531fc78f4eb3fdc541f5048ecaa7b19edc78246786769abb6e3caac3c3266c2e7422f3ae51ab777c90cf145473f7474a97c4149ec78be78c9c769fc8786bd1063dfc6f2848478ed100bcba116a1a2a5ea}
\pessHexLine{5e5566c4c72ae7cf40f8387a2b216847e4ce00fba31effedd53fd6bc2b05101c1d9813812ef08c7702a595e65ea7500edcd7876079e3620c2fb01d8bcd3492ee62632afd89cffd38157472e4783288874346725cf16395955d1034066871cd3c957604c1c39a742498cd9c47b674ebef39bb8b9fbf5bf95c288729dd03f1141c84a7e93e6e6433f51307bd176e7bc4dd84dac5d68340e3d0364c9eed589094b6}
\pessHexLine{62d7fa64aeefa7c673cc27bdbc33fa82ed5cd895c1e5dd2be3d33360385484c86a111a8f7d85b6cde2364c78895e7855003a3033caa2978570474a3f40512773ff33d3f14fd60b5169091fe4894e7749118541bdab8155278e5a21aafa7501d4fae5af22f47735dfafc39deff4dc7770b397ad527217b4c0441ec374538c3ebe134caf183a308edba18dfa9dca487ea3420c4a37f34f7aee7ff0f03f71f97a75}
\pessHexLine{6bdcfad3af376ffebe5e63e5aa67fcbfdbd07e7933f9a73f5d7d6c286dd72f4efecc8b7df3e69717edc52d48fd2fbfb477e3e7355f8ca6ff79b1df5c5fd343fca2fff662bfbfd61fbc7ef3f6fdcd7a71b37ebd6ebf7dfce9f7cd7afbf3f56f3fddfeb56bea71e1c32fddacf76fd75460ebef576fdebffde9dd4d7bfdf600433fdd3ef1a7e389fa133596dfff4c7f7f75fdeea75f58c2eba7d7ed97f556bfe1df}
\pessHexLine{8e5fd5af7ff3ba5dff4671fbd7efbff9f3ab8f6a13bfeb607d88ea0f7fe3abd5f81978155ffaad1fc65bfedb3f442478599f7efff1db3ef935fce9f8f7ffce47f9a7fff8a7ff04504b0304140000000800000021002b380f0a33020000b504000025000000524154494f4e414c5f504553535f52415445535f564552494649434154494f4e2e6a736f6ead534b4fdc3010bef32ba23db5d292fafde8adaa7a6a}
\pessHexLine{0f148e0545637b0c16d96415675b10e2bf77b20b14aa72a8c4c9f6cce7ef9be7dd51d3ac66982e715e7d6c569f06e86f6ba9ed29cc65a4c709d64a77acabf582ec118605f78dcee6dd4f9c2aa11ad54addb27503d3c6a863d86e7b3c4e30fd2a8350ad593c71dc6ccadc60301172b0c2337421e92cbcb45a88e492632a6b97990890e3ba394592aaf8fe20bb81f9aa2f6151d60618d34e6b046e9105e6e99795}
\pessHexLine{181de3805c9105b8b1fe21de3142df6dc6b4ebb17614c5b6f498ba3c8d9bae8ebb2922718a3d146e0a196197ca5cc9f8836c643df97276b6cfbf9d1e2ad26da9241d0ef3346e6fbb30ee865409bea527deccebe6730fb516926de3d55822ae9befbb716eeb02bc381f5e239c20951df1f6e5b2841edf84916c6fc013a888d7ddb4a0ca70f916812d7eeac2ff06b8a2965cec7b758dd3807d37e1b687db3fcd3a}
\pessHexLine{bc29c8e6f91c633d1ffeed7939e1cf05ea15086d88f9eec0fcf8ebc3219fc735f028324fd2b020844a5c0ad029a10cdc6b959d8ace4246c5631290b811da8b1cbd8198adcf3e78b31fd2bfe85f06f524a5a4b64e4b88dc711d95f74e268e80416bce68af0c432d4340624d8233a98c0828786256080e493d492d03feba0c4be898d53cb22c120959a694352c8313d2d3f63ac3ac94d26b916cf2c2d016928443}
\pessHexLine{9502e33eb04799affb0e9deecbfe440e924160410b0301b3a45346aea834e833a664052566c127ad8431ca0302682e63501a648ccc2dfdb93fba3ffa0d504b0304140000000800000021000f0efe5b790200007805000009000000524541444d452e6d649d54c96edb3010bdf32b06e825012cc14b9ce518042ddaa26883d6bd9b22c7d6243447e592587fdfa1a414050214a97510b80c1fdf9b79c37770d7a2}
\pessHexLine{7924bf87d4227c41edc16048b423a31346200fb75d87ded211de2bf5334e4117f56a5dcfe12ca24393d042d383938d2a313bd36af2e7a0bd85fb3eb5ec61558f1701e704079d5a47cd85d209023e512489585feaf97c7dbd5ea35e5ce1bc99dfacaf77572b34d7f385c6c585ace8c5e5d54d0d9ffcc075420153700576a642f6b075fa11018f0846cb0eec316d213170938413508a60f8d09113ca168b30f486}
\pessHexLine{30ce800334999c95985aa9ef79b845e44af8419444d8053e0c375b0aa299432f7bbec08ee9230911dc9968ea9c3665f1fe76f3119e29b5aa9cd34d6497134227d40ba9b258ee4cafc4080390af1bb2b782270cb4ebebae87aa7a091db0cb947c15306627d2aaea819b084b190c24faca388e39a0529bc26f808fb06991031e222ceac54c7ecbf25b9de959733e93f28a5e58969d294e264b558a79c7819dd322}
\pessHexLine{7c59af448024b7c5509738e802f32e42968c155986b32fb668fb26902d053139499dd5812dbac11a78ec1c194a607a23834a106c3632650e96fc60bf9d54a5c0ed03e7ae860fe35491f8f1896cd60e920e42230e88da5a2a97c8f2a874f6179fa98a0d3a7efe8ff40a2751fc3aa16f3cdfa2b68e3c9e0c10f4a8a80c30fe8179ebf19db83361a5453649db9eca62823152feb15d27a72d4e46d4ceb13c311caa}
\pessHexLine{d28fecd1a77832d8afa0cde19f40aa78f4f38f6f5f871e8d2f9d3b7843ba591c27668d9c834168756ccb8ba08f241dafb3a5d15fea118317f38ed0e0781fc5fb3c9d072d2f04c616ca33244e84ed408243028fcfd3b07e88ecb7b5fa0d504b030414000000080000002100d0ed4d2819000000190000000e0000006c65616e2d746f6f6c636861696ecb494dcc2b28ca2f4b2dd2cf01324dacca4cf48c4df50c}
\pessHexLine{b800504b030414000000080000002100d938004410080000181e000020000000757073747265616d2f504553532f41494741726974686d657469632e6c65616ecd59cd6ee4c611bef329ea1260e81d71776dc4073b1b4492b58101399b588e134098257ac89e614ff8e7665394ec35e0431024d70039fb9243f204b9e751f424a9ea6e369bd4683493488b5ca421bbbbfeebabaa6651a56dce83a06e97b94840}
\pessHexLine{14752515fcfaece2223afefc97bf624a5cf1c9e2854aa3af58a244129d7cfd194f44caa313a196396b14be39bbae65742a64d20a159df3a2604df4a6e612495565131da7e9a3d2bb68978f4aef8b367f547abf4dc5d5e3122caa749bbb7ed3b252b5057aed580a95151ce99f568d0aec2696e79af30553e4dae884352209825f5cf2ebba6af8022ccd8627c428084a56f0a6660977e130100e82aae6654f6f9b}
\pessHexLine{466015595ac5cc014de9a4aa72cecad3aaa845cee534da8294af409442099623ad1c66257c02b77ffc5b08b30dfe7a2d4a7af50c5e86213e922e661b2d94f8ea5500205690e1e226ba6239bc8217a032641fad58de70e0f42762aa2ae0f6c77f983d47f0720ecb1bc8d8154712785234e7ea53a80abe66b73ffe33089e1f1dc1571907d4b3c5036bc9eaac9733bf81049d231ad540b582aae4605895159a8295}
\pessHexLine{29f1c7cd75ab002dd24470f4dcd7d3d3516be494e9322e39ea93a2860dc9752c25bb89aad56b34826fa432c45d094b322d3d19e5941e225ed4ea0697b294ad6965490f689f52c90a369083846c0319d76f1b8c15141eb5b9347c1af12d8f89d902d0cdd966fbae355767392ff4c6b9ef3a73cad2ae73a162b16adcbbec5b8e326899344d7a455654de3bb8f4c951b8d2db0599b392bce899c524e8c888bd71d0}
\pessHexLine{3091369ed605434147ce360e8b3ef2d0495fe28fef2cb5ef91960dbbb20f385af7389898c358123a969e512c69ffcf1d17632f5fdc851f5c833e867b9cf2b252dc1782358d5897052f552f0ddcfee9af40d9148e45d4f626312d11ef24c9d88b3d1f74152804dac6db285cb0e88ca0b0ba6bd34ba7ef024f9b8c125e948dec3b8e0c5ce7d7984a301b048d457a1d6b22190f232559d9c08cf48bae2b199b848a}
\pessHexLine{43e3a6ae92294ade90853a67a3a66a65c2ad293a6d9fa9dfbee6c9c8759dcb3149e45078dca12a69736cd596a8d2ab9febe3af5929caa8f803cc7a4e22ec2d101a8f531a663d25747e9f68d9e6d3b1394c0cdc8de85eb118b36a5fe5342e1a84cce8e7067e065d1f0833672a4320a47cd512a1cf5c04f4d40910e7b88601113a4f1ac17b3a73cf94446b88239b42395fa90b436ed639c9fa0825c10c887f081f}
\pessHexLine{e8a7572e7546102ca6104cb4a558678713efd0437b30d01c6a26e4e7a450e33130e173224a266fa64164595128f538e04c3ef36cd185f3216c67be225d38e27e3ca4e17783fb8992511f5f61bf4032749eea4e8c4f3426b83a68721403c2d44022435e3b6f969fd9355d0f3565b73013b62a76e1004e8365622dcc1ec2ed0a4c0fa16613b50772a10f5956c5b9d96f9dd485519e352ea8359269fa30d675e3c2}
\pessHexLine{597670d96455b7850ca6c43dbe8395446092ab7c3e4ad1f914b2172e5fc63acdbdb4a0045b6cb5ab31e1ff8d61e53d861d07cbc3969513cb8e83ff7f37ad470fed2acab44da89704d7373b907f072c4df16fd32eb1c060fd7907459b2b5163797e07d8ac53effa0e6b41c1900c97baf792f8ba5c83ee6cd932e767df986475e4234ed932ab6a74857b19eee1c7e1b7c9d782a92403a4d361abadc58d485eac3f}
\pessHexLine{9ac03343c22c3815fad5237fd569d5af7ee0af5a45fbb5e7fe9ad3dd2dffc42eeb1ef85c2854308746615fcb647a948ba5445884bed54753cd6955d22fe35b5dea5116ea825557d94e989c3db4c2a6a1be63c329061bf43dc3b27a63bae429fcde6f422d1d0ea05ba07b1caf77edab8fe2acb9e751dff8fa288e957b1e1d3ca30fd2fcb8e7c991dfcc619c151f3e6ceaaacecbfb8d3faeb0ae07364e23638711}
\pessHexLine{136be381d1db2bd324d852634aee007d7a679c545272ea050f4fa0915c07a2df54fab9b1023ddb8ed8c21dca6532dc2330a9a13d0226ace144027ffefb5fb6c5b5ddad0bbfd8a3830fb1ef1053597d416777ca83bf3a32eb3d3c296edf374f0af8f7cd53e7ca7b674a39f6644c83b22a93aac0ad54778032b5d4d7243b81525f0098eb9428313749775375e682dd6bf10cf1985f61baecc4033b5b58610c557d}
\pessHexLine{8aee9ca204eb02dcfee5eff0923067cada1fc89f814625031c77a43682c4cbaa2dc9c8f11438ccd8ffa0943bf893901f7dac45788ba2a038e6c15d1278393d541453502c3a980199760f7770da0a7dc2c76d8dc2ed83e293eb95d1a8a8ef4dec9e2463e51a35f72025deaa5a6c0f94398d2ebdf85e65dba1839983074d10469e581303548768e215da1d9a8c6f44a31ea09e581b03818768e36aff81ba10f03d}
\pessHexLine{b132165b0fd1c6ef470e550841f5a91532b8bdaf42baf53dce735811ded93b608b7ed4c7223cf457f4464b066d2956952ce09b96a5b494c09a6153a2c14c77bd13d075fb1e0f7e3f7ef182f0b73317540470e35b3d7a1c433e9172cbfa12cb435abbe859e55e153a91aaec610d3eb460fbd18365a233f5e4a70f2bb4536072e3992ee2d676cc851fcd9b49dea634b55026363437d2ddbd0be4b9ae005056c170}
\pessHexLine{0a2a44d29c47fadb40d52a1a6c245f8b06a724100dfcfecd973c35e768fa696a1c2257825e61d46c0b034be3f05ed884c435beba501468b3038c1bdad399d017ce7ffe6172ab44ad31d3b304caf63b21298b6eccc519762c215ce3787f6fb38d1b2cf5843efc20e553faff9a26c3fe9e6ef68090c8c2fbfee39a7d231576326facd5767439b009239c4ab16fefdb7af4517d8e9ed297d07de7415f6c7691d192}
\pessHexLine{b8c9e0bf1300edf5f6edeeb1427f960a47372b6321fb4071ede63d83ce3590538de9e7e3816b11041ce37bcbf7bdff00504b030414000000080000002100cf798f3ae5110000924e00001c000000757073747265616d2f504553532f4149474e61746976652e6c65616ee51c5dafdb48f53dbf621012d8d4f5d222f1b0ed05ba85ae2a2ded4257f05005af6f3c8927716c633bf7e62e8b8400a1ee2b82677840}
\pessHexLine{027e01effc94fe12ce39f3e1197b9ca4bdd92e885ddd26b667e67c7fce38db2adb157c36ab7797855830b1adaba6631fffe8c58bf883aa2a785a3ec67f76f560c48b2e8b5fa45dfce8e987f1477cbb4ddb997a921685f3f483b4150bfbe14f7669d9edb68f8a55fcb882db252fbb36fec9ee52741f37622b3a71c5e3e7356fd2ae6a66b31fbce4fbba6af99c290c5abee84455ce66efddfdda9dafb367294e60}
\pessHexLine{7ccf173bbccfaa256bbbb4ccd226bb5b88cb266d6e98a285ad9ab4cedbd9ec939c8f0701029745da76bc6959dd0063169c75555d15d54a2c00f31b5635196f78c61e95d9dda7e5156f60ecec435a33669fe4a2654b51c0a4262ddb22ed78cbba9c8b86150206a68504cfca2ac327152b25ea0d87955a71097258e1a4983d254e550bb544c3395b36bccd1145c08d37d64a1113e5a2d865a25c2134d65d57ac15}
\pessHexLine{ab92673351d6bb8e5da5c50e9601b600031e3dfba19ad55600b8e6002203ba60112227532bf36c05734a0e37ca6ab62b811f57f03d136d07e0babb8baaec9aaa6069dbeeb635f23d9edd7d6f362bd32d6feb1438473a040a20e5339b55352fb562583ae0ea1ae80330b0f12ae00ca8ab1abe650b10528b12f9e9ae4caa5dd78a8cb35f956cc3aed9fbecf5effffc6b16d4f0ede3a60262b60c9e842cc8f161c9}
\pessHexLine{eec0b0d75ffc8d5d873306ff057bb8fba2032ec01d1608b87a224afa9ee38588817dec214c7cfdea1fd674ba1fb2f7699186a719132cb01163350388fb905de8c700e9825ddec00c51826e91aed66cc54b540df119caef9a5d8b2e87119fb3521400eee27bac591674e307c0f2166961550d4bb61d13393c270400856bf6d2061fe1d3e0125476cb5769c812c4cf5c46845372dd805ecead15e032e1bf4c1ab1}
\pessHexLine{ca3b1a2e50ca2ce70f589e82a6020180c5aa79d4ac904dc41b7cd88279b3aa040b79497a3a6720e30eece1810238b7a42765fc5f2538b0f9fa23506d10a1c48ea417be63f149d060990a9b24adc166b263a2e4e0321344f25d4932e34be5611e57f50d0a500b4f4ba144899043811b68c6c070f6bc06f2dfbf40062e95bb418755b2b8e4e8f7802c5eb49cc580d87a574a0e0b267ad5e98126e4d410f4f529c0}
\pessHexLine{83bc241d7a48fae1688e54048eebe19dc0224c282c4306d3f7a00901a942501519de11a01fec17bf3083b47a2cd2165ca7c2e0e183ef499ebeec178e0c38cb2cf4ad0482924b57ca2e2dca4ea7c4e1232c3241468a647ce31bccb97949ba0f14a1fa92c02996fc5c3403a62be39486e9c840d9232ef2fa2fff20b38b58d125d53251ff82c463d17ed481a9bdfecb3f090a86a6492077d877d8b7809b9f71036f}
\pessHexLine{adc0e04d1b24b00280ea296b52ef3bec7e041232fabf26e04aaf1101c2a086682caa5d8b18ac0d06a49f7481225057f4f190ade116df43ccd703241a81810e9ff43c1c21462b68bc5c3c9013da0f5a16968a157c87b0ca02c9678b09f02ccef8a26863c50e5208bd48e0702384af84cd36ed1639cb610933fd258d98f7ce2c5ea66898e0cd62f262a45a983e758c9e84eace9b3d4017998461284140b2b7052d}
\pessHexLine{7d0b18caebd98f8dda03af53a9791683fd77c72891740ad6f46e9a54272f1a541f64579ea52ba5472c5763141a961f098c4e15724d5821bec7be1dc2b5721e6a6e4f85777ad34fbfcfee85703d9c3ecd0647fa23760c2de5de346b483b8dfb3da497988dacca2da4f7da2bb0d77ff8a376c9935a4b03a47262fd90f1b202a2adc5507c6215e1a7a286142152920084c98ab467255c13a9c2b7c058661d535807}
\pessHexLine{5e0bba50a68354499621540bca1a8648cc06f42622db2b9cf32129642a5f1e25a91d6d26a892d6aa5dcc2469d6656ae22386c354e518343322b4e27dd5488ae76cd7623a150cd841401565648166752be25f6877918743be91f17c797c434f41cbc54fd2521ce29e762cc7f8a73d5be01d00ea2ffd4944a4b8ce288cefc55486f64681b98a713810f1b5d3985cbd39b0fa7ddfeac61ff5c990f498395e0fa449}
\pessHexLine{4c385d9a7ec5e9d79c52a2dc321f2ba6268baa69f8a21ba45aa74757a90c4e66e28e3039ca613768a7706a4d412afaea3726998a5472d6e76056394069a8636a422f8481c35dca4531325592f4fb88968464f230205001f06a89702a29671aa6454e411cd8290dae8323a6f231597b29159db00fad63bb728969abb53c2a4b5d880e3efffd2fc00dbb1289607936d3f5911d14460be7aa949289bb5b56f78573}
\pessHexLine{64b2d5487667ecbcde059c8e414b0f3a849c1ad8d270d017a752365ffc95b9519ac837dc4b6dee592b5c1e5801e2fcd155a4d1bd0d1322253d904d44352624c189582e2380067f97515f53186345151df00eddaae2dec1f4cb190244ab5cebe1d02c612ee55f8e03b3e6a2136f0ecfbd3f9edb0b96668e042ba9b0457b451294366ab9f2bc40674a18da831b67b0f6cc79a307dfb70697589ca0941519506090}
\pessHexLine{f087aae30a5939d66941db156a34aac5c78a608b5fa7b08e22cc87b09fa55d9c66590218548b88e9cb822fbb6491960b5e90fea885f171bb5b2c9292272d2f9672025ce09caa44efd62913975fbb66c7e796524ba03dda03f0b9b3845251055bf74e5efff6b72c58eea8bec6da0592a74194051737088d287910e86c565625f67c765d7a09b5b02a3e9762ffb8caf8f1b87442e891ae39d8e8c214fdbbec820d}
\pessHexLine{c7c303d9fffad044a2cfd9b7239620512fe774b9917541bec17b16a6881c20b3b183d29d3bbacf3776fba0bf9b61796166fab8222ff9f9d88271654cc06030e2d42c0b2b8beca7804a96ab2e3f0736031105397ef509096b88c0c7f67c13c60a1f9cf55d80b4f1f42a377d3dff196f2a14a28c6ffd9a52ce6853307ad89eec8745a42b0aa66a52ce9d0a19452e5b8cb2d7abd07b2355b018b7a14f8b5f1a8e4c}
\pessHexLine{702edc06a9f63be4dd7cc2b33acfef507a930d6b9df5799bd692fc131ad7139a71b485ed510bddb23e411146adea61773fa1ffa9616d9a148b3c2d57dc22d690e910ad654ee3cc64dd8596577c9f2eba417fdc76261ee99f9cf89f57fa5f5d15b0a09dcff719eda33d692adc5709c634a1aac81962b2c761ebe8663af507644ed54c7f55e1d55367ab458cd556a7335ec595fe62f34d12902faf73f2a1a38aae}
\pessHexLine{f5eff22691edfe5c6c6cdea8c798c7f63b3b03a318b1ec3926090549d54a8af4a8b9ae8c8cf2fbd51f1547203e3d0e9278cc0a05b6ffa5d7056660f238d184bbd0891a2ded58ec05db3c705d2d2454bb4bdcd132d712e275d56c1cc5333de80df69f8fe8484f93de8cb07c08531b5a90f877904e753beb892b3bc3755f9eb2870524df1b5cc862ad66ae329f6ec2c3d830b598b5879162262ef4eb82fe80547d}
\pessHexLine{9d883e202ad1604e628cc22c00f254a4bf2dc989a36a92cc8e4a99d0c700500f0f74a892d7a3b1634da461cedeafcae4ceef87ff273cecb4773dcd99dab9b094ee3147eae4ba8eb2c1e2894973ed697b129d224ba85d3abf14cf9708eb6ac543e130bd1d7bef716a6e084cbc594026da75059afcaed380b57d4e617d78e5b59df1819e827b78f58af9c369c4b072fba1a66acd56672e01a4d503bcd5a19a60cb}
\pessHexLine{b73a42e2c1817eb08a922bc2003f3fef1f824ff1b98f953342fa4ded628df8d0c3aee1cf1a6c12cc712ab91ea792788cec2ea38db6b484c0cb0b300f9eb11d55a105478330a7a2e4c92ddca1a7830bbb32abe8cc951cdaf1997bd04b754cf07014fbc41ac6aa46ac4409e3c8d3bc477152f29289964e8780be6631bbfb9eaf1c96e7a1ce550e4bed858801305a182cfdcc73ba86c503ffe4305475f4d85c65f1}
\pessHexLine{5fdfd02dbd2edcf35ab63cfbc6edc35d86ba24956afb9512e93b6361b9634b168a7a0584a285e9162137e4a6756b58427d23410597f718d2d8cd875605270f7c19e89e52cc539bd537099e939c9b8d19b02319032bf22d0ab5a8f736878436f03955dca5cd8a7796ebd16ea362b9e53ba4b1fb9cf1382a9945f597040c7bc502e36d142e31b8b17c152ac6144836910be86f651a06402c9ea86973bfe2290b6c}
\pessHexLine{ff9b54ef58c7c0bbcaf439b7438aeb6d190c144e1927aa9294a7a3e489f2669aec0416c2a2c4cfee7377d3deca99a9ec639a2f761672effe18833b7aa41ee8ee81ea7ed82073924066831ebc65d7e35e9b7bcf18a3f6b9eee36d5aa38c54acc3f80192510c01863707190e435ba5750d25d3b8dffa535803065bc98cd9c856eb4eb0196ec2c82919b0eb9c371c1951ed9a056575260d0e688718b7d475c2374a}
\pessHexLine{acfabc016a2889f83ad41bd8fa924e6ee1e110c6945b91a7d326f1ed4fcb4c9e1ad308274537d84c73c13e3854d41b84d0bdc95570f44060ed6d2546119bb4a35a3e2969b41219ae8573ad9e590f36017477f5ad814b0b0b2c720cd418d454698ff2f361fc8c80daeea79fa9d3cdb44e9012d4709920cac050a7a2b9162da787b078ddcc74281258920af8e3eee904cf6958d7289fa8c354311a7142d0a29e47}
\pessHexLine{32ddcd8d370c4a2e4f3a22b0907864ba29aaa9e1e53484b4f39be558ccc0048cee1e51202f4c7045f621f7e8a8558411d9395965a6d3f1e35be2fd6645fc2117f3d5d6f71eee234c9f0c42a5ebfa9ccf7478b69b4f3efb718e4b04c721d2c96553084d1d003ae646c323c94134480a14ecc4a641f91643896e8e0e6cc22261aee0b579753d45a58a216f124234f3de2890b0256a03d885dc94f6f5b706e29b68}
\pessHexLine{b3a863f56aefb74f8324cbfa54462680a1b9fe501726172a80b4e44aa9b6e8e834ed9e05d7c880cef6387b95e6a2d51e0716e419dcd3eb935f3e909d4ee69c9238b58c4a33f1550072451a3615d65f0b74fa19ca77020e6c60e989cef6c0de7d13c3343a06dd7cd9eda003b31d8335c63b065d2ae8b8848c2ba4ab098ea77a230bd5b98b7edfb33b34f8decce94f4c72089813a0d23eca322842da785988fa03}
\pessHexLine{d11941522978c112fb7d8f5ce2aa8e6ca8199e6d8a4eed02747d6b4535ef5582f212a9985b4fe54d5ccce3f855d622ca35be9577c5cf93249858fbd4ac4b1abda63316871c5b68698809f7dca4072a0c9f1afaf519110371f2508a7ddc50bf1ff389d2ccb3b0a4b7c883a14fa67841602579b2cda09707068a308c97a2e87863f52024122234e754d08fc8f8e78c19725e18cebbefe928e2cf9a3ada4ced5347}
\pessHexLine{374f947226f2e98174870714b6cf7c3d93259b4c56374e2e293b220e519301b9d4677e132cf95272bcc3e11e3dac8f7bb0f29ffaa8a64edd82736876dc89edd65cabd32bd36f8b9727f179ae8ccbcf9cbe17f0a5298c55c737de53e9636afb62dabd41c5877532cc7e2675075f731a9be0d0dad83183f59f8bcaf8592ac237cd36b19b2b43959fc3f65691dc8dbc7db7e1ffb83c701bc399654a6f93f51f79a9}
\pessHexLine{46ce1827f7fe1eb39547268e320cd3fab95b4c0fdce17c58e0cb250d059349b3391fabdebc3881ae9e616f5bf62013073ed33e9e609179fc2d0545787e35376f8e0eddb17e85746055768ffad67675a2e5f469fe4906769bfef458cfc7458095745315f1853fc60d7723f2edccda93b4a31925ea5bb947295b1e49c4f2b56cf31dc919d743e17b7a43cc74fbce6153f274b279cb1b19a1ca50df56c6c0b1eb8e}
\pessHexLine{fc7ca056678dbfae148f37d0f166e3eb9b8f370b4e8953660dd2014f96a1479a8110aaf098adb745a9e65c480c87598036e44acb7bd0d29fece5ef8ff5ec3d815f348b9de8ce12fbe56f909897845d8959ba214126fc0a9c647259edcaec5c3aa288e9194d301e57c08f45da6427ab0b99945c2c72c99258b7f65e95ab48a403741000b7e961c40e2c5afd3a8bc62f4fa939c1da9a2fc452f0ccfadd16b9df7f}
\pessHexLine{b7dfef9fc90658cc9e97f2a8056df1e3afb744b4884a891a5ea4f2670e5af6a9952b7d1ad121035cff46fd8a0b5eeb45ec4302b855f0a913103ea5730343c1f57be9ef2c584c0a98caac6755b3c5760d90f0bc49c1c27f0c441431dfd6ddcdd31232e7bae19d64a68ad7fd8c9f414d5135f10673a3807e39e8a3f40658070a03d6826fafb0248c2fd356b43ffae54e5cc5edcd762bbb26fae5915bae752854f9}
\pessHexLine{2c4bf31fdcae3e71a2ce8228351b9e18896414e2fbba100be01ec95ef941a91ca8c933a548a859f28c89344d084f0bde605b0b7f94a84db7468fbfd90ef49b6c8315f8833f8d57737027b73c539ef13f9fbf9fcb69bd7ef57775aceb77372751addf7a3a9b399dd9a06e6f5237a1e10ae06609f6205b8e6498fd3bad82dd5839e4109629cba2530ab21b8becb3d75d56e1459687437ce157c389d8b42f8a86fe}
\pessHexLine{df20078fbe9fe09f4c6ecd193cd97cc8a9dfb718259072aa3cca3198b43633aa011fa64e96ae6733c880863f14f61f504b030414000000080000002100feae9a71e20300008b0a000027000000757073747265616d2f504553532f416c676f726974686d436f6d706f736974696f6e2e6c65616ecd56cd6edc3610beeb29e6b82a6ca5b9da75d0ddc43915480ab7a7852150dad1928544b224656bdb14e8a948}
\pessHexLine{ae39e4097aecbd3de751fc249dd1efcade750df4121bd8a586f3f3cdc7e1a7adcca62e318a6c9d952a075559e302bcbdbcba4a5ea1f6b82cb7c6a920abefc4ed21a7ef6ba1435dfda855615c7565ca1b7451f4ed1a1b6b3c5e431fe2310fcae828321635f89cbe36b052db37169d08c6f928d2a2426f458e5de2b1f04b43e5bcda0b9fd0ad943e82f5317437c229919508bf2e610567f0c3cee257bfc1fab5d2}
\pessHexLine{8196b0bc9ed62b5abfc25c6d38e0f2677a8ea267a7a7b0cc432d4a0826d027e10bd6991cbd577a0ba600a4423bf075ceb6a22ec1d4c1d6e11c0aa1cada21280f0e83501a37099c3e8bb4d139355a8716d8060b62ce4b5858c2c7ed2cde58660096710c8b828c4bb8fbe323ace27bfb6cb888002a61d96c878d840c50c45114241a87559b3eed013ea90c25059802181d67848bd148492e20db91a3bb85357b9c}
\pessHexLine{0c7b29cd038dc0c991d36274a3cb3ce49ad2e5466f1d3ca755516b6c0218360a8f1e0c7c73fe025c513ee8ccb643fa84ce165b6336cbd1f2d619db1b79385693b165602139e3ddfbdf9b13f8fc5717dab43e36b945b59554d39b0aa1616abe1e828a31683fa42b42709a7860989c7643e615ec5ab789ed79895d5b62649d46d6190a91fc20ac2d773c06691792fe82cea4a6189819fd0dc87d3a6fe948e8f11d}
\pessHexLine{d044225cbce8375a9f77d07546e6162b8014370812a9b982cd549cc0f413c7be89d23f75b1fcd76122029bded02190c32336220f049ff842b8fbf40f48ce2a1b1a5b53a9f0d8ada454e3000c0344cf3a2d94f3c49780ecc0209c8db32be0eec39fd37873283b53583cf2eb49f8c0686a61dd3bf6f34cd391894c95ca0795bf34dc54998810b0b281f8ae52a68207b96bd0d7595a62da7d1561ac96f6e2c09b1d}
\pessHexLine{ecb6fcf3ffd13de9aed19bff6e3ffbc2daef710ffdb3e25e3698d70181bca1505ad1922b52eb60dc061d094730d6b2008bd07b31870f44f888defa5c22bf0b9927cebbb8cf16dfc4b9adbd12eb6bbe258c9d5f916c21813803ebd93c10493a3ce6b77e4f8607eb9e60f963087a559a2bd55c942c7dbca70a2733857a54a026ddb9ef3f837c28764f793675fb82e7b62705512573d05d72bec7e7ad50f3169d2e}
\pessHexLine{bf2fc85bc9494d3a7d18c6616024a5ff161577494466bb7614e37816a5e44c531c483757154bb605f39a5458a50c80d590d6945ebac347d2dd24f2c9d03d7a32dd291c7cd7b447339ccbfe9db3f33bb74ff6d3886d2fa4e0d6264e1db839a7aed3ef59e309c5112cce07922207ea3effcd9793fa73e7e35d7d20a5741c937be7b5a082324e82139a1b39204014440c23ad8effb8fb17504b0304140000000800}
\pessHexLine{00002100dcbe9119b7050000ca11000023000000757073747265616d2f504553532f416d706c69747564654c6f6164696e672e6c65616ead57cd8edc4410befb290a71b1d919efee88d3c24a240824a424acd8dc5683d363f7ac9bd86e4fb73dde711609212ebc009cb8f1045cb88737c99350d5b6dbf68c27594822ad62b7ebffabfaba2695519970c7c9cb55224210692e55014f59112762e53fca58b2d342}
\pessHexLine{fbd7390f054bbe2eb3b01032d3fe95acfcef384bdea5f8a54cf384dff98f9916e111e1e70c8d868ef3c50dbfcba5e64b68e53437de1ce774fe91f3313c8275c26ee7896491c86ea1cc44c1d40e2a51c490497c8ff85a643c823c669a032ba0e64a3acef3984328b350f1824351c97924529e69b4cc122814cbf45aaa94912b404d580ba50bd448ca34735eb87aa30af71ce6705fdfbffecb9b41edbdf0e1b144}
\pessHexLine{afa2d0e859a5902baeb9da36365816992f980d66210a10d9962bcd1da6309098872f79e4c33728a137259ecd9594e48fafd728ce3354d0f044e43a8c4551035a2c288344e4398f9c48e897f0026381cf2fe1fc7481b13c2b53ae4488d9e85d86b25878d0854812507c530a8c0d186008622db03a4a960596c977e6a78e93b194eb9c851caebebabef61f215aa22823fea429320a60e110c3b260ab840356186d}
\pessHexLine{a64c6484805bc305bcf9e567cffcf7075c5c02f5844f150353b20e7e2ad2f5062b376590001dd872b7cd13fcf37b6fbc7b431f0e80ebf64158bd4f60eb934f8d5d81a7f4ba98a130b42fe77002c7f4161818859233a19e32ada7833019eea5d4d83d385c380e0221d11dac1219be0c52b41a8808d115c50e5cd618f428ef12b6b68e26de3d6b6e2b6d622d47197a7062340e756a237b02435d14bf34e278f83d}
\pessHexLine{2c0ee3ae49cadd3b2c27f2f3a812ab1d1ad338ccd8a2c90e6ec64201cbf36437b3aaba5c058a8fdf453a1b25cca2682443ef2863dfd332197da7f77d1b549c00b1eca570f67f18a999837d3db9a6de1dc9b547225da2a432e3d0816afb286866185eb5fdf423b8313dee5716defcfa279c77080fdb701a09c0e1b6455615dc5895593764413367ab1d2422638a68f002ce1a4753b3d767713a9f03b16247a529}
\pessHexLine{cb3b0a43ae782c5506d4af443d1c7963870c86038b14121652f980c4d1d5812c98de7e70010e27cb54a49f3c4307b569d6fe746b6b51666b99440d69749fdb124d4cdaec10a9b89e61623cc0e6594e019af131b30df86e5e5350230e198e418fd1b2a9f1337e8b57020a1281d3e505ac2358b815546bfad05e0f168df1957458ee4efe3d2bded02ea5342a795fe9986db15ac41f537cebb58d4b44d312d2b065}
\pessHexLine{1b448e0f258d2ecde1d2c8f23bdc0182544641c8f0ee9dc00cc50ca1c0959291cfef0a3c78fd37e0a517b60c18a07ff761917697451f2cfd1b5019156436ee8999d1a5a7a5d530d3d47bb7264dee315b7ed649bc67a48b0f1fe96232d271a3d1fa14ac18ad138381e89ba7c64b7e06679e49e7301bda945a2fcd7890d272cf072b8c1b543126cfd096886cbaeb3243a8616b276c2fdd76cebe1dad4860562473}
\pessHexLine{609a0d973db328f6b38709ad24ed8b11b08aed60ad646a96c5d1b0f545bde541cc92f5c1c4bdf9e9b71aff5aca3d8505f1857930475344d10c556699ba3381df696e035c8f88806a2b5aebcdd1d9464f9f1e99b8f612e69bc098d59ba617b2eeaab0f6075bdb7fbd50ac8d7cb4fa7539b8c7945a0ab7e57186717597933230e15eaf51a24c701832bbe6da059f19d47a648fe097d8651a11acde89a11b57cd87}
\pessHexLine{6a1f5c53c3fb21aef301cad5bd8514cfab16d621979a3e38ecabb8879b554744aa8775c4ffeb06b81935dfd2faaaa67c551fd057b51cde349753d4af375664352d520d44ccefb10bb83fa8cf412fbe05ae77643483b77ca239c2dd961ed94ad39a316b99975ee5da8e076db7ddf3a8fcdef8bdf2bca6844d82861dc954e3115d9907fc3185bd3d90cb7bb9c647d7e9f3aeb5bdb701e39aa27803785654d6fdcd}
\pessHexLine{75d4ff7472dffec6800742d097bc71c3472bd71127d607c0dc7d809bee1e1ab05f0371cc1b94dacb928e26f0db476e8a2187319f0ce3f596c45458be4125cff6b1394a29de981c79161df9a5fe2f504b030414000000080000002100116bbfaaf10400001d0f000026000000757073747265616d2f504553532f416e676c6543697263756974496e76657273652e6c65616ebd57cd8ee34410befb290a712061}
\pessHexLine{138fe0384356ec0e038cb4da5d9891f6308aacb6ddb15bd8dd9eee767e16f686e68c4088e35ee13978933c09d53f769cc4498615e2301a777775d5575ffd74a514695dd020a8eab86009b0b21252c3ebab9b9bf0bb9a705d97cf7856d03742fea02a92a0e4977774590945a7e0ef289a682678109c8d3f0a3e866b3ea7525105620605d3549202a4d0c4c89c5dbe7c750b19d1141642a62a086e730accdd804a}
\pessHexLine{8a4c921224f51aac20ca5139024ecd4a81395bb50a81187423fc9706926ac2b8826f494a4a2253b309ad4115c273a1f3d6184b29d74c3354998b2205a34bc64c4b225701292b845ea7548df04252d429e319ea6b4558b102bc6fada72892d225c2ce98427fc3607c16049c94d432e6c8b42c5e3299d44c7b86824054944343b33139638973cb6fbe96b422726babf5ceafbff74c5c2d6952db386c69ed9885de}
\pessHexLine{8036bb2feb924a96bc1004e936b11cc33748db82a92640064425a9a2728ea4690c1c47cb738c10a7634bb65e88f17d8d0c0129aa9cc45487805ca474d6d06e54c28f0b3887f5cfbfbfc37f766301eb875ffd6700f013849bf82e99724186c9d3ddfdc1d89e0cdd9dbc61c608360b779470a181d903f769d25861b24f8d1f42d2b20b306a7264037490b55887708e4a61cba34177910d6102283f8178859209b1}
\pessHexLine{a90c5f5c3c056312e9c2e4b9ebdcb0c91de1df34081a38a4aa8a55d4cfda1698c11c1737daa2c0a0a648e6df7f60aa8b62d820b5ba7a710e364719cc0deef91eee05d3b965b13f26d6c221bf5af5234804d75214582e114953e7327e4409e1092da6560d5d92447725df52299cb9b985d009b1bd30ab395d6a58c676251de4656c31c3fafd9fcb11c4ebf77fd95377189b38d8f5a3503706bf229a8c2cabe18c}
\pessHexLine{148a46f43ed2b24689f5c36f92a67542af35755e90a28832815220b16b447c7601720177b94a484123755f1349a717f6d03ad526e707ba9463022cc3392942ec72fa39561f33ab5d470f4706ed3bfff2a92bfc67260609f6d34d6f6e7bf6c821b1a142e64c1b50d8ea80d7654ca569fabedb6e17fea548b7523831eb7378811d13063e9787bb1b988b26115134f46f425892aa5b7907ebd8d88b382bb69a4d17}
\pessHexLine{cbe06eba6f7f0266770272561cd78cfca8831579c0b76ed77010f0d6b975cf58ee9e580d4f9e6cc50cb2695b9bfb996bae8dacc9862a8bd16f216b11469cf2b4b3b1738e644d8f3b5d509e61e84f47d17a3ad87568187a05131752bf7a944f4e36429cdb1bded713c07bfaf9a363b4e785877f12f7fae1970db91ee74e84b6778d9c71d062f8bae676aa0a1351561116d2a8ef85eadc64e927be7aaf5c17b57d}
\pessHexLine{b5701d7b26a41f9cdac9c6341a6b015b31f61feb404c14b65ac6ab5abb026ec8a476b8f817443ee255f23afb181e346756f9cebb84c3566d81bbd38c723362b2b766429b6f5e2b53fbf8de9b4ab64dd6146c0619ba971f7eb5dada1ef50d50614343534a4764305c79f751db7fcf116d7088e048b22cd7ff29cd56c1e008e93b341b72480f3bfe7b0ab5328cef66469f62979697dd84c4d751d8b95bc122c771}
\pessHexLine{55db9f01668ac604dc0cd6f6a9316776f6a069e0a74b9efaf9a39db97bb2f50d5ebe363a37697b8d74ddae2afae9bb93dcba1ed6e1f7da50bbc7f20ecdadcd6369bd11eacb6f3f00c8a0330f6512fb417bbff5c7c5142fc02236c93e87810c3fc3173a36c064f87970929326d3fe4766b632f128611fcc8cf7ea11fc601d1ffe81f60f504b030414000000080000002100276ac2fa0e0800002e1c0000230000}
\pessHexLine{00757073747265616d2f504553532f42696e4879627269644261636b656e642e6c65616eb559cb6e1cc715ddf757dc209b9e68d81469d80804c8b049c910105862481b062cd0839aee9a9922fba5ae6ece5082802c0c23d9190602afb2cb9ff84ff42539b7aabae6d53d43520ab560b3aaeea3eef3d45556244d2a83a06cc6a98a49656551d574f6fce2227a713bae5472a2f2e70b1937b52af2ae53d8b707cf}
\pessHexLine{a52e9a2a96baebd44b51ab1b79214515cfcee52495711fbf6732d7f2eb745a54aa9e65e722bfde27fe5b297453c9e4998c8b0457f9eab55c94859697e4ce6b272d383cf853f0673a2df2b892b5a4dc284563115fcb3ca14951513d9314175999f27e5c34792d131aab9ca45722f86eb6a4895308d254dc484bab255f0d3465254b01a51c932aa2e7229ee1afbc5679230ca74c60438954bd050ba6be96b7e035}
\pessHexLine{21556b1271dd8894b46065124a94b983a86e09eacb2135da1205a902179c64b5556a45e334789b1b49a8764b6f1a91d74d46e54c6849826fab7210dd407a62b41906bc5aca0a449955a7ac702fbe81e61bc5a9d01a7c53aa6068e61ad1cb82b0908a712a976203482d2a11634d4e262a56328f6f09c44d56b224d06742e59a60d67aa6f8b7aea19e327a44c1c16110e42293ba14b1ec0dc5e046c0762cf85d4e}
\pessHexLine{4fe8c3cfff7e4faf5fca1f6555507e090e30132cd2d4e64c2227d054d7e74d4ee1dc9e1f503863d29c9ed231fd44732cb47e7d4227ee2bc7ea359d500eeb25326f499f04841fab97572af25f14beb2770dbfc12d73fae377321f03503ea5f12da87533d635e5f8920b389b2aa8d68a5f11180470450193b5fa8f266931ff9497085bc3cc69d6a9c22032229f9ad3443b32346a59ad338b10d8fe5b23dcd7fe18}
\pessHexLine{c13f6bcaf51bc8defd4e56e2089d4991dcdb52d6261348441c33e57f987282cfc7f4e15fff25bbd369504b3ad3b26e4a5efae73f167a480b1da5329fd633437e4d1f7ef9cd59320cc3edc88e6ce930c9f0bd5e969a851e44f3a2baa6475eefc848e2435d7c321157c599ad436b5c8e1ca3360aec1da19c538bdc1de92ff7e37bdc1a40c22ca849a8403d4638066b63087a9005b634fe487ddf345c238daea65c}
\pessHexLine{0cc9fc8a5019858d57ef393e733584daad0b0c2d6b690bcdd57e1543befd15dc7834e03f37444569313dc6e6f1c0f9e71e69facac7bc9366d9ecc8279f25be095a42c4fb6a78bb905e71acb55910304d6f89dea8e21e2ab8640b82a204f353ee902a9f9ea8faeb2451a627fbb562411768f6e8eecb06b851752d972ef9d07a54d83a9c89c50ba08f7a2c059aebf1e78ff967e3c0b98c9fc91221fa19efad3498}
\pessHexLine{72b3c1949714a23b4e2b9161abe302d199dd1dd03b2e223f7e5ba0b7be5fb20c4f994e56b59a28f4d610bdb389b97753d912568320e0b6d576db932699cadac50ba8cf5a84711a55a8c13289b814bba881d3e1e7a3c78f1161dfa8854ccedaeebccc8b44eab852e6f6171ce3ed857e228ebfbfee884d04ee23fac2aab72c41fb15fb5e8ba9a4f94c5612da7940f1aad41ca4619fa22b38c92b796af30d490c4e}
\pessHexLine{407300141210342eaac430e31c0b110d3f60c1b38c18206eb2b0c9d5273b16650d70b925776078b5dbad64869807c400b1055c0efe31c889d306d21958396ca772c40a7ebf1089c804c8870ead59601a246a326934b43834b06d68705b9103562dea4a908537f2a02e0e8aa6c6279530a8017d9983c42bf82e32b87509e29c6204fc255aa4d7e48ad11f8db1b7c4c316fa627b89fb00d1b6f195af847b2321bc}
\pessHexLine{5af61e1b13265c01baa93528fbf09e3e711c0ce99d3cef85394a589169bfe33d43cd568fac6db589265b64ec33265ac1fadd6cb9bdbcdb0af38d7cee8a46ebffe73732af6d66d8e7531b2751acaab85175bbbef9ac8ac6fc8058b7f92092ccee14581ef6ab127ae4fad215274a0f9fca7f3a5dd678a2066c3ffea235dd7b2de3c57b63ffdd26cc3a7d62fd061798e386c939da95b10a6bdea1c0caa13ef1d07c}
\pessHexLine{4bee0ad98654642b343a51d617e813bdf65a39b919f11d8aae9cde1541bde52de92c41f47e8985db501bcd81d4553e1adfb185846fb93b6d54efdd75d289fa018238c63e4d91a5b7a8ef067bed4e1a0f716602d861b6ab7638462303d236d93c4041086df24991261b2a62bdc8e454743d44b75f1da18bc233912472e53d6943e599caf0e46290e27dc2dd78e03b293faf7067bfcbbffe86b5defb6835453cf1}
\pessHexLine{91166e582ede7dbb2c68996f7bdab218b95eb49f437b729541626638cecb60f1f903010cc35d5e5ab50a2fb8f551babd85b551d25ada808ad88e758cdfdeee4428ffb7e83f5a2a32926f567531f18ecd39bdde17ebd6ce97f6fc24651b98cad53e595cc35c6b6ea9987f82f4b8f2b296da5f6d68df211987adb671914f2b3a32df932607ee311967093ffcf26bc72ce295993cf9bba385a174eaf5cb3bc40a3d}
\pessHexLine{fcf76a107a208303fe7b79c0633c3f287443ba43ff3c3233c32171d9a5763e87157ebc70c46983e444607bdd210f05713586842d6c54cc10b1581bec46a2ae453c03dbba7010d17970a6349e6b7d888c65998957d7ece72ec3abf57effc7ef9ba0c2e2b68e37b79fb5ed1a16f96c5bef98a6b6d994b9133587d64661f4831defb541f7b4c859c8cdd43acd14b6565c4677df6cec2e93b18795fa7660f450733e}
\pessHexLine{d894ade08fe92d83759e3bcaeec61c70676c599f8df06fafb73b32a32f2bee3ad6e5c14468de49baebf53ee064d977a6cd9f7d119689b2e421012a2015f4f44b8326d7ffd7c3bd523a1a50c1f3be9580df17ec1f1de8cca1f5f07da2a473069c685442bc79d35b7a0dc6c37ed7382b5d9a0e9f9523d75a3acd34c2b3b8917c944fadd600b3862eb1662f8753ee6f3147686de6a31ec55c6665fdd1b661ddfbcd}
\pessHexLine{61650fbdc387fb9ce661c272a6b735b0fb1f504b030414000000080000002100f1de2c1e9a0b00000a2c00002c000000757073747265616d2f504553532f42696e4879627269644261636b656e645265736f75726365732e6c65616eb51acd6edbc8f9cea798a287256399b1e5389b3a4dd1c8c9228bdd4d137b8b001bb8c4881c8963f32f9ca16d35d8db5efa003d16e8a1efd07b1f659fa4df373324871429}
\pessHexLine{cb72360622899cf9feff67d23caa12e63845354f7848785ae4a524ef5e9f9ffb339ebd59cd4b1ecd6878c5b2c871fefc91dd16b96017c42c172c943ccf1ce7f1feef9cdf93739ab2fd980b99972b52e4c92acb534e1302bb6826602159e425913123619e8525938c6454f26b46e63c23f31acdeb6b06fb23ae6053f80a2f7193a06991f06c49e625cdc298c454102a499a0b49ae48c9c2bc8c844fbe95f03894}
\pessHexLine{154d1c03bd28f36549533101bc312b592661358de0779e31724d131e51c405afd3a292eafb84d02c820742b2c809132a040f8115c4a2c8a325509d5759c42252651c184b931599c30b9b734339b04a7906802226c2921720a0af04302dc90d8f640c44ffa856892a91c820acfd04f473b922293e02b6995090d82db0e6a4342c7320ae024ef205bc003128aa8cf027a4a4b01a654d33a048b082c21306142a21}
\pessHexLine{02cd6595f9cefe630764943251d0900d6bfd8c89bc2a43261c272f58464e1129d038e3f265147125dfe6597e4bcec17e58f4aa559e86f6fa968595b2150565ddb60493415e282da4f4f60da3a59c330aaa3c3a3ec07fbd05672c7cc50a1993237ce700b379c95292e4cb6990e6594e3e53322727e4d75ffef9337163f846c9affff80f997bf8d5c775fab7fe7af20254e710f82f08a90059c7546d79410ee0e9}
\pessHexLine{fffe4b4435072ba3cf890017d18f620aacc788640ea0fe4d0e341492a76c496109d1ca22ee5b2afd84050a513cf7fcb42889ab9f22b982258b200150d4f325583620f71ce79a969ccee1f1e7a266e3e35bf61303bd1717c435260daf0614e2bfd36f3df2b984153ffd9047a4f8b905e99ee23e564abee0600a6ec9a22a842f45ed291e298184882db47d12f74ad3e0e90f641434f801fced3bb6f2f59a9aa253}
\pessHexLine{b2d7d0541b8f6f5e028da259b807329a9247e44aab608f7cc36f59f40e88014f93acb118bf761af87eceffce5a00a0fc56f58a8a00c25387da43a5e53e8557465555b6c89348bf7e6e14d700b4d0a27a6ca8f7a574030d20049b0af8d923e353058e8dd0ba44b852a9f2840019e0dca0bd531f8ce78a45fe197cc08258c25bb5ca87f0467d81142125f0f244d9a7d161c348e3eb7e83d4225823dccc8af68904}
\pessHexLine{7fb7ae18cb96c96d50f6d718031b918f805011c668597d2dbd55d1ff5cbd3f638b44272b7f8e46d811d6564cdd02c4f715cd64959e2b924f7919565cfa1c72c0adb26cd7bc7f4723480bad5968165ff194e92c78ea6bb5a0463cf242e9829057f096bd4c9679c9659c225d9661d57b679af8767f432521b42820c0abc052e43741c997b10c7876495c30f588853c62ca23fe48dca9919287d1486d2e6fc8c7cd}
\pessHexLine{ec050d1193367e6be9f6390c001554121232ede43edc05ecd34523f039b2b6b55050f9b65c145ab70e44afb3308fe01395ff3dcb96a0e97a71c497b01dfcc598dd2bc8f0112b216469bf0a105aa0523d39f51c2d292bfa2928c1dc8e6ca7175897c473581c42025eb23b0de71b9ec955c1fc90966b8ebc4774aa0a1ac9842a048ded80a4b5831da2b06d98c1026a97c0b01b871370808b5eac5acf013d11f63c}
\pessHexLine{16f3c9023222d4800309e5f0e0c9b3e3af9f424258f7c4bf9123dbe1655504377979759f70a8239eab36ff55acc535cf570051ce86441bffa3b538da8d0d5a78c33921855f907713b42285a387b9011221945ed2b18868d6cd705d9bed869614b8a48e03609dfa632111c9b459353d02790d097b3a1210410d56b86959474c50a72226fd0198dc41c01e90af366750c853f4e9869aa30dd9da20463c50b11b8e}
\pessHexLine{e059a0c169000b00f0e4007475dfec8c0cef19dc03ca6f3936c6afd7acb1615cddddc210d6adaf75715d34c6a614d475625fb87d6b8c17a67484004a9a1dd0cda420a2c0f37ad5c4bd9d67632de15e36beac7d4ce118f03172d97a99c90a83bee6ba58165ea24e3cfcd9c35b978b53cf6b749330495abfe8f904be0c69212be46c83a79a35030e8a1022abea6d4b130c746b7cd6c8cccebc92b8f7477ca77643}
\pessHexLine{e3ca7c780abda65079a79b4b19562a588e8f80f5ec5060ec768ba0f01e16ef5af129f09d4ad456995ea7ca3c83ea683400bd87505e2fc3f6254241281cd367a06c85c81d2713e51d946c097d2e2b4597909e94b44768931c7222c017bf6f657933209eb5d6a62791b54818bfb703c536d2c64241eda9db460d4c28d120b73e705a082da1a7db4a48ed7998749e76a4839311ae6284dbdab186edd7ef34bd9eaf}
\pessHexLine{a72eafafa1fad3743f3d3e3ed2a4eb40aeb18eb360033095d71d7c0cf3a0f18235b67c58c39e93d6234dbdd4a55cb3436af33c3c3a7c329df6b9e83ab5ad059c24d53c58132103350030e0bee0026078b574dbfc8dc0b43dead0302c9b51a928828fa74fa6cf9e0d897d13cc87c8db60ec081c076dc39c28c0673887dbcc071486c6ec471968413d847c4464dbfcb5a17dcd4c2cca7b46723cad3d742d346c80}
\pessHexLine{62886e610d0404d560dcb7a75594741be4a1cc504261aee3f510ecb2f9dab1900eb6b6f5e7e8583383ddaadb40d06ad085855bdb8f7a64d62d47674df939bb5fb939dbbabc9c8d969333bb9c44b6c705de17ca80f08f8e0e2ce7b32783c6c94b3d95d5b1c8d588ded088a6d07ef9a16e12ebe75b681c7a7986b49ce642eab670488cd8ce0da30ad46e7131607c5839ef38f69a6dd9d544d3f19e05b1b76d0b94}
\pessHexLine{7febc5683bd15df7bea1711421114e72a1939fe8b269886d33ec076cf5d87f56454ba8e8860a82c34e72e8b50cddfd23265a70a9905d62d1bb9bdded99ba7ad7c4e12956140110cc9f1e36e9c3abc3ef90f3e90993929d15f82d6e1e10fd152d750ad88910d5729c6cd796585308adc947d8dea846a4d5a969f4eeb0895a15ee6fe1d93570f22063798099b4046c5b44b57bdc0798c4de96d9d86bfa69cbd348}
\pessHexLine{9e252bf2d18ebc13e37613bb349c18eb9d981a60d2848289ca70ed8cf25219783d3cd8b66f35e9c08e00a6eb473bdc54a2b83dfb848477e9e1f1eb3e79a98e3cd51126f2065d7573ec3a69e4b77fc55678f82a645985ed3127250b202571d03af60bca4b4ccf2849965db3242f983aeea4739197735002d06ece63997dd8a99b799fec3f6ec60d96a483e1b9dd2d5635df433b3732b033c7843c6bd38d0514dd}
\pessHexLine{d93507c7add178e456189f6ebd707d95df0c0387b0a83356331019c571b836d1189b69ec8a61da9971602e81dfbb016bac16eb8d5b0125991a84a3e5025c0b539d1cb5bbc0bbc95d1827bd417d7bfeab629699a57f8057f8fba2a944f0b458ad00cb9281266842869e5e8c34c948f9a135947a6171b63b3f2d85dbf015e859ce64edf0bb5980a48df3650d6d47cd1d9040fc89b12319d0aef6955da79fdef8d0}
\pessHexLine{125df23bb6ea4dae3bd694ee38fd569ac3b9699e5dab31484a5efc8994b178aecf1cc44577343e541bbae395a567958c5b4cc7761d86f7a852876e88d0ea71beec88fbf0ebdd67dcd35d66dc5d9fcbbe1a6dc1fef080e13b24b2ac6573088796ac0e54f1c29ab78fbb4c1d6f3604d73a3f1cef4afb232bde34c9e67e4700ca11ec2380f58205ea8e7482c29fa0742e74c6d7f7a430e127bdab54f51d2c2e504a}
\pessHexLine{e51272365d520e699f607199df64e6225173b1e9b1be17f4580f0b88be60d4dc26e259985491be99a4ca2402f6b3a01c2f1249644874b23e068db32ab322d615942b5985772ab2de618159dbb1c666ade7ffa501e10e992d80fa9767d5544e7d0a3e60142115b24355007f43961128e78540819769b85c79fabe0fcf24c804ea15d3402a09424b19e195213956ead8e4aaa03900a91d6d6c0ba4de536163f3c0}
\pessHexLine{12e937af5dfa37a25a99c5952d90fa18815c0eadb54eae86ce1e60536b7f5bda5eff169a5f7e194304e8bd5b6fbe2db9a26051d70a83c60fdae7c37474994469ccd434ee0b71f9a106d894cd7771fba8b19d6ea50458dfc52b155ba0a3cd4c93ecee76c9c56b901040efea465783f4b595d3e494161627c3f160481fb5c02d611a95ac05010c575ba8a8b922b226f66091e437174dbbb74918b8babe5f5a7746}
\pessHexLine{e38945f065c6f022467b83cf22c971d039efb8def97f504b030414000000080000002100fabaf66e2e030000cf0a000025000000757073747265616d2f504553532f42696e4879627269645265736f75726365732e6c65616eed56cd6e133110beef530cb704910df4075011126d289403a86a2a21b582c86b4f12ab5edbd8de36a1ea8d0b0fc01bf0643c09636fd24d4a5372403d914b56eb999d6fe6fbbed9}
\pessHexLine{2d8da8146699ad0a2539c8d21a17e070bfdfcff7a43e98164e8a3e32c7c7b7851cb342e147e3c4e198793c426f2ac7d167d9ab539c58e3f113ccb23cf2208dceb26ee701f48ce60e038266419e63d72113dd0be3ce3ade328e50984a0b0f43e3208c1170c27880426a7a4a44023656cba1d3cd32cd4aac9396312f6031163595ac74907ab427c3ae1032966dee9909f4a92714af6542c9dcb4cea2c7a5ee1c0a}
\pessHexLine{c95958ecd06318181ba3a164930302160a64c1c3c6f6e3f8cbb273e6649c0f5c5ad8815fdf7e5cc1e9073c4167c07e82967566e4584947b760cb0febd3365c3a8a38796f04d8abe691ad5ecc4317e450a2801601ac385d58b0f344d7865648c13b400d584631d0cb1dd36728f223fa6b2f3c8f331baa18b1036fe4049b96f727c8abd866de9b8534439a17831ea44a6de283a835a5adeaca0287338ef7cf51d3}
\pessHexLine{70d21c60e725ac504e1ed86884e2c3424e06d0bac943ce8dc09bd561de43bb3e6edd1070ee51910ae39456256659449c6e1e9126d7c23b8fbd7f9ce40a9a12a966edb9ee5e67dc2fda6ea753abdc8392011d53c0a5e3950c8089e44720355795201790fbc318a288545c11b59ab0cb15325dd98c33a53c302dd26aa8c5055fc9541d6ab1de0c5060b840b22f4594694dd08571582e697190b60c4d6e49a0ab9a}
\pessHexLine{805fdf7fd2cc00b637b6369e3f8787f0a54237edcbaf7f4eec336c462a8a2925d4bb6b7db50fac51536d4ac9542a777f24a56a2b9b6a2f9c1146ffa7f5537eac3e7038929e58f603750752681553a8f4d028d1ccf205981247ac7d7befcde06e21f20ef9cde96fcc7a4dfe82d7ff4afd93c75b77f23ee77ccc4892e3f5b6460de4dea9ae21fa8831514674d93be9a29c19574b1b2fb155fbfb782cfdccc54806}
\pessHexLine{550afafd5da0b7baa8ed1aefd047017d0c90eb67bedd7df71692b163dc599e1d93a5e70b225c984e41a1b3777e74775340d0a4d30218c697553cecd4d61f12785cf27cb325af495f589c7f257d73e3d9d37f6bf76609ff37fb82d9d7d321b91989c3551f7bbf01504b030414000000080000002100f3f4dc88f8070000be19000022000000757073747265616d2f504553532f42696e48796272696453656172}
\pessHexLine{63682e6c65616ebd584b6fe3c811bef3575410604122323d9e2417ef7a108f3dc62eb21938b69305d670881659123b26d99c665396bcd95382007b0d10e4b83926bf23ffc4bf2455dd7c59a23cf2cc24f243527755753dbe7ab07395d4197a5e594f331983cc4ba50d9cbfb9bc0c5fcbe21ba593738d898c85c10bac54ad63acc688afc4344326bf44a1e3d4f37e758dcb525578030d7585b191aaf0bcfdbd9f}
\pessHexLine{783f85ab1421c1a24298ca02caf610c025c6b5c104440502e20c4501e96aaa6502ef6a51983a87321515a9cc128857e8156851dc82281230776a6f2a0d183107a1113269508b0c6245aa11adc12a8437224e9d10884596559e2149b1cacb0c4981992c8869ef8e1848c15825a8f76f71b59f29755b97fb9a96164867965acdb5c827c0dc33b9c4c423f97281f6702b7ee274a2fd4ae4e88ca9cb963384af4c05}
\pessHexLine{398aaa26ebc93fec38c8c41dc8cac3a5884db6b2cce49c855475455f4521b2d53d51b3c57b3d4be8eded7b747e8e552962ec02f8a5f55c1b1355620127aa2e8c2ce6afa5394e126935eed6d4b2fbfca620dbe91d2e29c8989c4a1b3ef2b613f35b178c63f29a9c71e868b35d3c174982c91b1b495e76e7af7fbf405924b874e23afc3422fa857317ed0a4da44acb9e8be59724c14c5190035ffef205bfd6082e}
\pessHexLine{303ec5d2a4f073dee3082b8d3938049fca9c90479451a9eec0bf854378f8cbdf037a5bdb07ff25fc016e033802fb010e8f60baf28070536145dfefa449e9eb9fe01eb582a357505152c0f59a981b4b52d5714c2c47afe81b402ac8ef694967be802f86d281b286a322cd6a40784f844c44cafe0c0e02d8830378f8e19fc4ec98f41d5c9331111f72f339a81ce762c09e11bbbfc61f84999abf24d37ab3f825ca}
\pessHexLine{9280e6bf15c6ee47f82e92b31969108479a91ba247c7356bb12a2aa3ebd8280d5f7cfe6a438762cd0456ffe07dea8ffa7342c2e82fbbd91e58992055278385017ffa447cd717a61ceb8dc5ce416a6a0495ab871fff754b0adc3efcf86fde1a4115ea886a114c3de7ab94c847a8c88085d092a10edf954ecdefe1fa2d7ecb702a6fc06f6a056d8de46d78ee7603f84e13c5b7bf510994dff722fd13e6436d2843}
\pessHexLine{a966f85466ea983e742528001d806f2cf12150a52f0597a29390cb0b26e105bd050379b1288d2d568770c615afeb0d5d6e87270d495f2fdac3e004ec49c1206ab6104449e7e9c366a9f7fd235d466273125aa16125efb10b535dcc54966cc83ae57e739ccd95a6b4cd2f7ab9cd5b13ac3359985589612c7412513b6080db7afc14ca867a785e82b3b6f758bdfd2599e6cade6b51c96acdc51ca647761e1ed199}
\pessHexLine{84b26578102e443669d3334e4531476896a9703ce58e2e8104a88272fa7ac3dd5d646ea0aeb8d6b360597d6d08d8ce08b2905067564eab352d1f7ef833e180b268e8b175d3ee52d4ac8a51677501f71c2332ecbe35eb91821b9e6fd4baef940290c5e2d308ca7066229206118bd2b38cc32fe7e9daa275c34c73037f6f14adc7cf1cedfaf814dec984fad17a3250493cb00e845fc07ffe01bfa3e12370e1df94}
\pessHexLine{208bb2a68eb72602fc21d2facd653001ff05fd2dc397f43fa0579f794e1459fa471ecb169cfee4559bb2e157dde2ae2a045de691dfa9722d6105dc175de1d7bc4bdd61ae39702934424fdd70655d7881735991115e07712a73bfc73854336a44bb3b7369d3e2c8c6e1c324acac04e248b537e85c8d01c77adeca35ea6d4b659b9403de7033b2474fac32dc4e7395703755b3281b5388fd40581d093045f2e385}
\pessHexLine{ac821b6b56d15533025d884bbbd4e1c202fdbdb070e9f02c102c787703751b50eebc4cad2d096715691774320ca94360a62eb0a2ffc398f8335b126800bb0f5fd20f8d17e996f035a4ebb5ccb252e88971e16d145a3ef1a04346ef42ab25fbd0ef9d49128cab1a15666467d32e8b916871026cf8a06db241a86a4335c1159551fe2d1876e5e3d9c769aceacc4cb8aa52d970434848d32844543007b52317fa96}
\pessHexLine{e61b7cb76341f41dc3f3ede7ed66b8f43b5f6e25df0acb257cf6592306f8918e7a1a7967949852cde18722fe22089a4ac2fa7f432303f88fda61c71b8c98d63fd16e5778d9654c972383d6bebda90ee6f5a79ade643882b41d706bb3b09db19f9d5a9b9b992891b388a1902e6e3a7519d7db3c1256ab3c7f34c1a40b9e968f60cbf9831eccf372c2c7d8f65ba8829fcd6be73c4e2bf7e84ec033ec5eff09fc3d}
\pessHexLine{fcf56f3b50d974a1671d0a577625e67374cf9c1f81d78f406b9f66d6cc28565a9328f017bb58dca69c73d1b6c361d100bb213ccb64e9b2f449947739f441680f60e13cbd765544032bbb3c6a18a347667be3c7ed10875d62e0a46fa91afe7a2b1ca1a04e1271e720a036c23e698118564f2eb7dbc1b4e06bb53d7ba936cfd4946fbceccd19e6534cec2d0e79b5e9590e1bc236f509b5e438ab2d05759b8ad4df}
\pessHexLine{93b998a3672f3404dfee983ae15bb3ab94d046bff48c4fad94cab949f98077b5209215a819ab371553495f255620325560087bfb6b806e2ef8aa6722da7c92c4849d614194cd55d4097bf244eab89626b40eb54af7d9e09ec13e14a6e3f0a390b6dd672735fe374ab4c2ffaf55a29f23b9130ce2de4327b23fcfcd503744d3921dd87648ab9bb1eec317b4beed619c405577b73456dadc03f7d7ccf174450e9e}
\pessHexLine{76e7878d17fee30eb29db0b7a6ef3e64a69df0462cb52ed8da5b060c0ebfce17575ac4d83be4d8b4d8ea2677fff1f50c991c3697ededc5540fadae46f0dbaf71c5f3f7f87d5425e705264cd2de79057d85a1c14426ecf0aab1e29ec7a04b95630be3a1f90354920726dba34d8eebef8c36423724dbc58d9e8745327ea3ff5f504b030414000000080000002100de188fca17060000e813000024000000757073}
\pessHexLine{747265616d2f504553532f42696e4d656173757265644465636f64652e6c65616eb558cd6edb4610bef329a637aa6198486950c08983267282164852c3095a20864aacc895b40dc565b94b5b52925b51a0b70245d1632e3db44fd07bfb267e92ceec2eff644956d2c41793dc99d9f9f9be6fd79ecba44cb9e7e5e538153188792e0b0dc70f9f3d0b1f89054f8e0b9e889869fe70c1e3520b996d321da64c2934}
\pessHexLine{4b8fb88a0b9193ddf382658a4c3cef8b53bec8a5e22370be8ac7269477e3fa27703fd6254b412f739e009ae93967aa2cf89c671a121ecb446453901360a0d83c4fd16a2c32c0f02f4380e733eec5b2cc347e2e33fac80b50659ea7822bd0330eb1940586c01a20154a073091692acf29cc125806981be624b437479342b054ac70ade515cb7c69778282ab32d5206c64be60b1869c151abd6caabcf04a654393}
\pessHexLine{c544640223a8328eb95290b2f310aedff0bc8ccdb9ca59cc6dff1e88ec892d3a3932513c4fe63c83211586d53f10fa7e92082dce78f34d2eeae78799ebd211cf14bf9f4e6521f46c7e42dd486ca82dd3847a74c3ba60e5798aeb489a31c29c2dbee458e29833ada07ffb26fdac199cf0f888e77a06b768cd3b63d8c671cae1550e0770f1e36f6fe0f4297fc10b09f908fcbc90d382cd71e9d83ef5e055816f2f}
\pessHexLine{9e4804c09bc6dd1fe2d721c7f64e04f6d4c7eccb98400279e558f43c2fe11318cbc5b758f210e103be40b747089161a8294ea870a23dfc462df3c7d8b3446d0ad6837f7fa76ce1e0d00348b9431fda1c1cbac77a0f171a4478c65267bd508d6112f6c329d747703ac2d519c3c1cd689d8c0ed1db593d46408220b7f112ed0014d20a64962ee174a1822a58f510c952e72542b81320e23f04f0b51986d9335272}
\pessHexLine{ce472e296c0c859f1472fe0d423bd9dd00ccce779914e7708a298fcc8b45ba7f46112231994004512fc454fd6e262ae7a80cbdb0df73db2377846de04e8d088963349e8812465fdf3a52774b5ef7211cc03517123d94c6e123cb246a05b945c678fbf8fd36482a100e4dbaed99501acd48182a0972599af244f63d29d719f73a936ac50df6abd3a61a98debad8f584de63d83650bb82c8461d751b742e8b975b}
\pessHexLine{fb63626cefd1002e7efe0306834f93a6ae67e859597d37a87b66e1dea28ddd789d33d66c2c34f1027f3de6d91435a44a2b11535a3aac55ee842b5916310fdd8e0f68b916939a42045c17039bd5c66f1dc89c125462e8481035dbbb80757e298ae7c15a52616a6d0f2bebeac3ee2c0c644ef382e391c151f30370dbd3b2e11b3523307b8e8069ece1ff065a6c6c2de72d4c08172edf68cef24e1265868763026b}
\pessHexLine{23c6852cc5a3810e1597c90c61fa94e97085a21e19a9de6348bdae4fb777232be47482374abe32ad37a77a12d2d888c716fde05f25e75d3d17139851b815a10fee76d04f6775669a439ae50e799ae546325cbcfdd3040966ab8bb77f59da100b9d63d80faaa7c13523843c55d8a14c663ce8b7248bcaaa346b53a13672a7214d12ab4ab59c8f25da314be8bc5ad5401c2fa39829bc096dad1d8dfef9bb0db2f6}
\pessHexLine{86019c5c0e1f3467b2db1d21bb0ae0e2a75fed148ebed23c681479f491b618adb5d2aadbfb74d269dbadbdb50dafa9b84ddfb86df1b11e5b187507102f5356c7333707e2066204a911e5f21c067818d2460d2ddb059030e0bd15cfa489827322e66c65fbec64d5e1d776652778937a32e6b5ca0c436d5c3134cd99281a9ad2db7adb897c1be7b02f7d29c0bb519cc89bf289a1ee966153a6611f6df1b21fcf8c}
\pessHexLine{35f288fa87df5e0371140eef39b29a55c7e1d76028bec0555385930a319d5db9ddc039f8c61a2f86a8bae04fca0c9666af45b0ecf5aacdac8dd9b4463745a984e29d5aed77c6d44d6b8b7e6074bb85c37b8bb5ed6097582b0a62e72f2d5123da3beda1cbd7ce81503277efdc836292ae956d49fd01abb65cffecf3bdb9bea8e6bb4ea51a4bd66eb9d36e7025d77d35c3a7dd9a7295a01052932d236bcd83ef3d}
\pessHexLine{9056307a6d2980bd9d361a205b27f31573faf84a60d92db711fb668bd1065a5d52d7e7ff0e20d59caecefcf6915f43d836a9e2ee7bb4c85f6b739384b40496e15864c9461e5730b6439766802d6c7423d77f5450b8c874a9f3c5fc99d152a2d1a5222d533f748d96aeb76fee41d7aace4b43b7b7fff6d533da367f77bc57c3df44e58ee5c72673f77c5e1fdac859385a7204c296ff27fd07504b030414000000}
\pessHexLine{0800000021000e23c34d91080000c11c000021000000757073747265616d2f504553532f42696e576f72644465636f6465722e6c65616ecd59cd6e24b711bef753549043baed51af560e10601d0591466bf8b0d928bbb60358d00e7aba39d3cc76931d92ad9164ec2d309c9c82003e1b3072489e20f73c8a9e245524fb777a34527681040b493364b1f855b158f515b794595db020a8ea65c153e065259581f3}
\pessHexLine{e7af5fc75f0a9588b7bf972afb8c0bae73964d49cd652d0c17eb5728cbd45c6a332575c6846627c55a2a6ef292649f5fb3b4365c8a20f8f505bbaea46697e0576a96ba9927073f097e0a732952c50c8315e230ec60c3339343a5e45a25a5869554c0ae98ba8134a94cad5806a22e99e26952c092a39a2f72066e11d790e6b89580959225189c60229519ae59720305136b944a4466a70ab94e2c60902b1a081c}
\pessHexLine{00d026c1df29591ec34951003a6acd4022f87542c835248a41c6759a276a8dca3b8c5592e16e01b976065ca4459da1f748c35b0db2369a67cc6e9ea4a67606c4f052824e56ecc0a8246568392bb9c6fd54902884ad127573b0aa85751ac22aab825d7373d30aa2d5898044ebbaacac8c33074dcf2ac9d188e0e0491088a464baa20dec919d7241677fc6c83d2a0864855e1b1cf9195f73a38763cfc99b64d060}
\pessHexLine{f4545ef7d6778175eeced00d7f912c0bd61b0d02cdcc423ac46572fd8aa567acc2e3393a3c3c1ccd7dce1265962c4138344b02c1159e1da9846f2a7806777ffafe1d5cbc645f3325a1ba0c828cad7c5084e863943857acc263cbd070a822b7049e1d5360bc707141679139a33f86f0083e42b91883e408bf7e1204e852891e775a1718d13b351fc22ffdde5600f7b8815aac6491b9e14f41966c9d040117186b}
\pessHexLine{22f5e1bb100efe2eb5debab0551d91eebb1ffe117690683416ec67773ffcb3436c035a2f56780576e9b6d622ec237833801e00842f13131766419e586856ac20b4463907453106a8d00bcc32005eb8921bfcbea03f8aaf73daf506329662ec47f6f38433a2c89d99c5fa8aadb9364c21304c4eb893b3f37006ad223290e429d676883f1d895b790af79d5ed89118e3e6c3c0f747ce3dbbd62c6b8e2622aa920b}
\pessHexLine{bce861b894d7af0dab742fcea2f89657f6bb921b1d8d8cef9be6c07351610ad9013fbc75411db56eb8fbf66f70cacd572c1d050dc2c684021c8e7f051cd5c65788f018e3162346381464cb6055a8f19c2c569c5726025660ee71ea63b9c2731f88df3ac44bfe20bcbf75573d7c81c6c2a9944574bf7333e6ced1fe76f0bc6f68ab5b1f4b5827964c3d7a7f376643dfc2772ae332a92024b76dc835e8b910b569}
\pessHexLine{76ea459ad441b34e78229b92a36b16f5b3975ff60cecde0e41785ed84a1045efe01b0aebaf7f2333a8de4138c72f73a60c5f710c47bf5645dd5dafbc910b5fec503c36b4930db1d88f1e43178ecd7c1392cd424a5be803b5810b2fb2607fbcc4118da51f2efc46e8ccd9d0d293dac8323152c454ab382ea39d2f2720d2b8cb4af8a9b97edb6a5ee1a44fc7786a39f983e4efbefb6e605be41290f6e1dfaeb0d2}
\pessHexLine{17fa7290ddfcc2d6ca3cb962902f3be1bb3fffdd8a77e561e8a776e59687006f0282bcfbcb8f76965d63a9ef6cb6b4422f96f8a73b3f6b0faed141239f2f9bbc6a7a39d53c3ea76e395df35be6b7ef6283061f6ef2d0e0d948378ddc7dfb576802cc47e2656bdbce68c1115f376041ff88211ec0734bacf086210fb23911b9538a4c01e33fd12e25529eef91aa8ce828d2cc44a539b24a446e72ae037b6fad7f}
\pessHexLine{66b0c9192e50e02fef41c96caac8311da7394bdfa21c123f5de34eb80fd2bb55c28b189048350e25240babdc2692794c03989a88fd52d0dddaa4faa0983bdecba2f1044a9cc54f946ed04983937381bfebd8303ca60e7f1eb510b2e6eefdae4e84a9cb734b62bbcdb5ac55cace1a085b5163f7076be94e14c8a19e46a34bf370ab7de66922682fc9c8976db4ddc65cbf302d4bc10492b92fefc3557a178b4a04}
\pessHexLine{c29b8e028bd91691e6f06f7daddd71096a5beb3eb3dd4b4b1d76a56aeff77e12ecce868ab4dfadf17aeffaed222c0bc5b00b621a7a9cd2ab240ad011c966d062d80f7508321c57a9793f48dbb23077da77b3a2b6ea0fbc1b4d3a21ec2eec1ccb39a855413f2ec7500b29b0b7bb624fecca03c5920c5cdc37ad2860935a2b8c1bebc6c2659cb6150d1c2551506bea36ddac4f44b2c014d66b12a560d4a311149f}
\pessHexLine{b15cdbe8dac44196f114666780b51c671c5f0e4e437946d34d40d84a2e05da72e1f5ccda784627cd465a7a353c6545a13b8e11eea613c4700765bae3207b0b4d0f1ff122bf72812a675b44673eb36901e3d03629b3edfad381479b16daa27de6396413ce317d8bdddc31fc0229c43d09ede7534049c16ccf25b3fa674327cec7009be70e6c8c5183f6c9640aee5812d9dd27f723c754fc916748c3c4fc484346}
\pessHexLine{3b4f9844b7cba6398d5661abab44bf52b3921b2ae4eeee817b8e6186a7b02c64fa567f8a8bb04c336102ba91ba7ddab8ae0a9e72ba85edab90f2d6d3db0cc9d8b491015676490f338ae35eb8c9e07a5947bbcd91661048efe5c9278b86d04e1d0276dd7d355d550c9f929bc3905e11f6c5139dca902b7cecb5003c25013ad6702441c7f7068e22fc74345e8f0a5b050865fffefd38480681303a59cc7358b8ac}
\pessHexLine{f2fb4364e096a65034be7944dad8db1c13cc136a429bb6eebfeef237ffbbdefe0106dcdbe76f1ed1dd6f1ed2d36ffa9dfc23d1bd4f577f425bf73bfb6660dcddbf0fa651a7dfdbe2c376fb7dae78626c31ef20e7f47178a7a913db447b28a545fbff402b5d1351d957c4371396d85192de4fdb378f65a91334b5a3faf9c6bf094c11d79e1886c82319ac533bc56229647c377fe5c2669bd6b60243100f24bbdb}
\pessHexLine{e73e4978bde543d63b34baa5c023b6f94142b4bb9e9b0f454e4fccac7785e6a81881ddc752bdb03f9e9e416d4208edf5f68f6f364539bf11a9ddbe6408dd664c7bebc925f8f71174d6b7925eef9e2c48af48b826ebdce04734521fb3e02b6d07f05870c37c8513fffe97bf8af689c125ba98f0c65cfcc12e756d373dcee4ccf5d33d278ff0745d38e19d419f8063be9bf97a3bf3d9620f4fcc254f59431f2668}
\pessHexLine{2213d9e4ff4bfd07504b03041400000008000000210042eaee1c6d0900005e2200001d000000757073747265616d2f504553532f42696e576f72644b65792e6c65616ee55a4b6fdcc811bef357549043c898a21e491040b68c580f23c13a6bc37636c00a138243f60c09739a5c76d323c9da5bb0406e41829cf7b287e417e49e9fa25f92aa7ef035e468647b73897cd00c595d5d8faf9ef2aa48ea9c394e59cf}
\pessHexLine{f32c866c5516958457176fde046fb22567c917ecfa8f4595bcaa8a6515ad1ce73797ecaa2c049b813922582cb3823bcefede4f9c9fc2db94415cacca9c4906f38cef55117f0742f1da7bc7aea1b49c5e72a48c4a5957f84646f39c41c2e2226115640216459e176b96c0fc1a22c833c9aa28377c208ae37a55e7115d0c114f9c4c0a756b2df1ada8e3980901cb3aaa924049b4c8389d66390a8b146bd4882e61}
\pessHexLine{57512cf36b90485254d992a81c25304aea43c6e3bc4e32be841b56158077b1f7acbac6e7efa33c4ba08c9204b9d181c0d9db771c1ead9828a398690b9e669c6c8726749ca2645c3f7d4baa766cdab5f6c6e3b3a2e6122538cde4b324c964f69e7558d9b7e7283a5aa0f7ec82a32d49f63e9fe2ca71049361512ae3ada2abd72c3e67a54ce1e8e0e060f0eeb72caae49c45c8fce85707f4e338095b68d39ea1af}
\pessHexLine{e0c31a381cc3dd9ffff12db88b3c5a92e9f0c1f38c03f7f0c3a8ce8155924ebb1c1ec111d29e38008190ac043788aa4ca62b2611616e10175c4838f03c78723b45a39d0b6e9127a0e438f4f41792873e2f2a2652baecf8842473dfd1077c71002e620ca19725ccf39a3b9202f11976d47dcd449d4bf8d0a8ab956ca5077dc361979fe320b68a8aad348f108153df6b34575109fb00eebefb1b2000be6231acf1}
\pessHexLine{22940ec06d5d60197801c383600e77653e514700b245c39b0e79c192c917627e8e364031b93d4ac2b05c307c8c5acdaff1b4c0cc800180b172d95cec6ff7ad92668ae665a95f2bc11409bd7dd6387448d755471f12bc8843f2efc0a3079eafdf8dfa7bfbdb434ff346b62185bc0f5f4632c0fc54c7ecc55b1f1df177fde5fc7792cd34362229a338edbb34b1b8ff03a7e440aaa1273391b224b01f08fa9e76a5}
\pessHexLine{4989f6d048cc5b9b360135969c0385062507391c333008d26afac0bccec880568000412125e3c12a2a01699240f0c40b6eb21292204e8b0cd3aa67382f89738b4117d50ae248c817172002cae201e5f340c10c9f54ca7378f6eefb7f8aa0a825058d8f96d2b45189392d31273dfb75d973fbddf7ff6aa3495b7d2c9c7e44dbef1497060f892d749ed6b01b9a2334553f500725216094ccd1b7e6355ee3ba534a}
\pessHexLine{ea228accf56d9ef2a65be65896be68ebaff5b5a7920066006f2cd6b5a0bb047aa87de677f35c27bab79f2d2bb6c8aefcfb90bac1759454d4abaf882eb42afbb0dd5433d2b9c416039e3c7eaab5bf1c77c0ac05a0315f9833bec4daf9b018561a0c83ce703ae93340ec177515b3c0909f52a16f2eeb7aecf24526a4e1121aa6fefdcc661b4145d555fcaf824a1f48516ca46eb2cc4718e3be00d45a9d40d2fdfa}
\pessHexLine{087e093f7f80c11fc12f3e3e4cd4954d9cdc877545adb1de752c2663bff700a3db1fa0d107b2a72e5eab8c87d81a2d34a79d6bb7ba9d02a358b165e438efb1d7522dfa87d282e2f24bf635b5c5e5ec61e8ff5021d9d7bf2fd041dfb67cdd337c7ac62a992d32c492abeb2cd2b4fead3c5d71c97fcfb0d35b6b4976aa8947ba261a6cb8ddf6fc5c0f1d8161bb86b3404d235e3baad80051cfc33921e218871bf9}
\pessHexLine{42a3d41c0812dd867f4c04576bb8346c42f60d195ecd26034e187aac3a2b84ed4992b0156243d832aa04525033e7aa81e758e1064e8b22ef871dbd6d236e4a2f1b603932e914126a1fe826a5d6c012c458d79f91712550d9dc6b6ade5485d2d39a35541abd679092321b56df808c3e34b4ed63a816b931799a0c4c3d8aa18e252d672593b25f203123624def60c3129d799dfe1f4f9bc10a8520f0de34f0d5ce}
\pessHexLine{180525f1eb82126e76ade78d5dc719f37a3567d538ef81875b96d609355f50e7bd952f92613f88dd4e3ab7017aaf6eb0c6fe1f0fde02a7e9ebe4a971d52d08cc43dae8274f8d5e9dfcfb52d995840f89d007f380c4564f66e68cf6b43be2d033e3d269416da9474a9294a8d339da465caf3a51a75b0a1376370aa65431b14e52f4b6ced674af2a86b220661b135054dce706ebd98635fd224a2dfdf3ec8a2176}
\pessHexLine{5992c5916417572cae953584c5769b526f1a97c669c49738f0621ce19498a2e04a1478d2c499c86e981a13bb3deace77618237ed56725a5cd118a0f863a9c2bede33e326729e5f87063637133220d17ffedde681136818537aa3e0ea30bfa1a961809634a1178369aec1cc3488fc0729ee4357e1501624dd6c203c6c8301ba4285817511fdf473998fd6d52743cdc8d40efac13e039575311e5995c561ad1ab7}
\pessHexLine{901886d962315e601bf89555e7bebbeffedade431ee8dc62dff76b979aa155e3f060d393807dd3d39319ad17f7e042addfccdaad592e66bcc479328d84dae3e910b7db3cbb312442b57ea45876a2856415522aa7f1259ecb687fc8e38ab696660bb9df6c198b6a5f354e4dae85bdfd26e075db10e2484b52b44d899bae27f2de3a4bdae20a777ff901a7479d15a6f385694e3ad9aa3b578e662d6596418255ee}
\pessHexLine{6d87c831ae3b4ea214cf9f9c7dbc5effa3a5f17bb3fdac4d4d5b676277d7f2d9c9af3b8cc427101ae17ae5dbdf5efa28075195400420d63b15c1ac8c3400144e9afdcc568c3c32b61debab356533ebe4c5f288c694b6222982b02ca8673dc05cda3b8072ea26c99474f5f2b1edfa332e64c463667870ddf01f83e9fcdd012be54e4cbe6e7b65fb2ee0ec676a85635bf8fbdbf64dfed4c6c3066a37e89c5e7436}
\pessHexLine{b1b93dbcbab2ee1a5a9b126e0bb5ee0dbb85d9a6660dc3cf147e145fbd0cd69a35548bec1160e0d1d6c2e6fa70419defb489870a3e57e413ea7ddedca2ab2d75a1b79f81ef2d656c2be76e51a942fd07af53c8bb0df439e3823dcb97855a7ebf6e4dd78aa9cb28ada8b0760bf50dbb085de94c97184673811d6a736568a9a8fa3646a0e1fd81423f01f7c87efed386c7608ffe84d22aa6af515b7597d60f39b6}
\pessHexLine{cd9891d40ac26cdb77cc649e1eac50276b6ce257166b7c12d22facf0a9ecfcad05853c54d5f4a81325222dd60f4e9e9acd88a61389d2d3172a7f84ab22a10e161b12de983d22bd958324f656d81accad7248567acd088ab9338d82439cc5b14d8a82a3deca5ba532bdb63a9ec85876c77578f8c0add6af07c1923738195f924ce63d6f6383d74d700f5a89f41ac76959a6b7bb7a8f66e4b1abb1ae38437e2ccf}
\pessHexLine{4533e5f93036d1cfdae9577940cb607a84defe34c47f693e737655a3cd9293aae895e027c96e0afba079d51277176ad30da7c19812f747c7d9faff14579f07523bc1c9f954b10da4e80f76c3fff5f05f504b0304140000000800000021003a6c8f7bd70900006b24000023000000757073747265616d2f504553532f42696e576f72645072656469636174652e6c65616ed55a498fe44815befb573c8434b299}
\pessHexLine{2cd732d21c7a2844d7d2624433d3aa6a8134a5c48ab423d3567aeb88702dd9cc6d84345710e7e13007f805dcf929f54b782f22bc56da990585102d756766c4f38bb77c6f0b77564455ca1da7ac1669124292958550f0eef2fada3f4bf2df1522fa357fd8b67bc5f2f5150f8b5b2e1e88ec9d285682658ef3cb1b7e5f1692cfc13e2579a89222779cc3839f383f85f7310716aa8aa51016599972c52164a5aa04}
\pessHexLine{8f0e145ba41c16490e25fe4c42869b65cd999ee459a2148f20c9a51295668c077ca8781e222517cb42645233a872812226f96a063259e5c87c8d9ab030acb22a65f4e00cd262c544a2e20cc55c26f78606578b7555ce8081e08a25f428b1c25f2cc2d53c02157327e3d9820b1927e561944895e4a1cab99410c63c5c4b1fbe5412ce8a22e52cc72765952a482429738be2a3c4a8bf2a34a756d54ae2dee28156}
\pessHexLine{6b1b313451a2aa881fe86f4b2244d90fcf0a9143caee7ce7e0d0717296715932b441d775ef6ac68e53943c377be74595a3b4abb344bd8ea24425b77cb051dcf7172ef3b088f0b3c3e482e792bf4e5785b61e610105d73bd788101e5d24da354c3c388ee42a284aeda98cdd23662e78a962f8ece8e868b0f72bce845a708696a35d22706ed1411a141f4b78058fdffde55bb8f98a7fc34501e51c5c0b0edc1a53}
\pessHexLine{ceb7c8f4e0a340b26f7e5344507edbf275cf71f59c0b85b645255cb45915e297b2069e07c203d720138f11bc644803e7bed06aeb48f03afc6a30d732bd216035aeb8bce761450afbe796aeb5557d229c833ece739c882fe12e89d05e5a7978753a0c4edf6cb78f7e6a1ef623a6982f930df711e627b8fc99e320b00ac133c332489958914ec7f0731872b1fa9e121cab7c59a49121f9028a8caf98e35004328a}
\pessHexLine{3ac32b373e7905d639ee56861e717cfce16f2e728dd9ad3ea02bcb80dc1ee63dfef0f756f608b34ec445509ba56b8f0bb3676d72ee1b2d1ebfff714a3f077a1a6e37301259c56b393487800c1c2c1385820ccc8e1627c39ec0ef771cae0d11e75b3898a7dd117f1e6b6b7ec5949faa80d602c9d365c390e2e5682f16e80cccd8142d896a059a56698ce389d7e80520eee046c6c5dd18224fe0744a343a0d65d3}
\pessHexLine{769fa1887781acc270ae591b6700f07b4c9428acaf301c65400148162162f40e7d886485ba10e2103949841874b763daf35ae7a24765901579011f192ceacce3c68cbe338da80566948ddef99176363514af75b521f060e8632a63b0419b68a1b7ee2f6033800279ce3d31ac3db2358303b2079dda5b5f9875e3c25558e42bf1c5c032146c395f9131f003797bc652106ffce319fd7bd29a2e2e7b9186c590a0}
\pessHexLine{2dc125e5fa096f4aa391d8d70f0026dc9a117d6080813b99274df526ba262193414f915deba531975ade9d68b6871ac55a11371de7d7193c4003481ddc6e820678835dc500acff8e191af63eb1bf49e68df7295cba9b01ff306f1cb97e2ab34923ad48c8cb540cd251a2c4bfc5d6ab10ba700c2319cf34bb7eb17c9383bbac7248e0f4177d76fe2d4b3b8621be1388800dd1efc879a890bb2d65b7bcc9190d26}
\pessHexLine{b579f708e97e5518da7ca0c34ea7621ba04d38e443deda27a54b6c95a1c8d307b8d18c66748ebfe2ea32e5191e8ebda7b57ebd465e689ddd1a63cadb64ed79ab595d8aa4768d21ec94917d8ad062d860d4de296ddb63eadd02db2cec80daf4bba8fda53abe52e3e9577b7577d11dafed6d0df06c97449bfd148c6c3a9309f68648301693270699388dc07a5b9345dc5fabce73e3398e78a40d0f9dd5deea8982}
\pessHexLine{78b569cd4c199342f51205ac7d3346d823f44882a710b04226d5db4b48b5983ed5c0ceeaba591d0bbb2bbec209868b5a7ac46722e3468591514fb31d0b943e00b5ac692b3f16a5d42f2a4515fe6806ae159195386044560daffe69a4994dcb6258ebea456048f2b21acd5214f227f0f8c73f018e09188613bdaa035b8d66d8231ec69eac3b4f9d106b91227e3f22d1d7660472b727a3366576c064f15327eead}
\pessHexLine{898cd2f9b0d8982afc2235d8f3b54e6d02d23f838c893517133d836b120152d872d1c58a079f7c52370aaeb1d9306535031696898c959ddad567fcf8fd5f27f2b887f263f2bd80254b251e7b6a641b196fbf162c440985815ea3d7f3cd667181b693d798bf06f9774da5e7b91eb5a28321d6cefc8fddeb75eb35365a55ceef150c9a9376703240301d4cbca63a16c62cc7812ea00e3f59c23657d33547def87a}
\pessHexLine{14e02faf55dd89be6c1c0cb0d8eba390668144cdb9600815119275d04a4a9b03f222e7c0119120091eee66060ae5d62bb4570307592d1e024cf19c5af94eefd5b53012fdf31fdd66244676264802252a3ed337543e7d0d581ecd3029fed9dc7f7ca9b899b3ec0984c73117d52efcef39ea25dd84fd866d1ffe608c8d2e10cbd4ae68a393ff1a5775ac67d234f93920ba99cddb3a8df457c8d976c5f47f1dcfef}
\pessHexLine{db099a3fad93a9bbd14079d201d6b4b5af6f62de5bb4170cbc410965c6276cf48e1925935c89027088b2ed9d6d282805c45e4795fab419719f3b5d093673baf03d80d7690a52b1156a502cf5c5268ea9a1a05bdf3baca84d66a6bbe04ae99c604f8d28091f48ce441877ee48b14e72aafe50b228c20c4cf69d69a7daf5bccab840da94b6f49d12cf128c9e28919894c40a51040787edb087153dc05e044f9faa}
\pessHexLine{59aeabdb9db15ae4990e86930d5ddb7d0c691182359e77f032dd8cae4f6fe5e2028efed7d5e9ffa82f460f5408363c67bd974f7ab5d73e5cb384d327933dcfc309d15efe8a03464c5e43b69520d83504c3a6d1f5597e08c24220b49481e0c4756d7d4dde5e8a4ebbce307c7adb321a18ad638ca35eae97c51964ec7e0537e37563397a879076806511e3bee418d676746640f18b250ed5a3e1b069337773ebaa}
\pessHexLine{cf784ffbdd29a9fe24c903cc8bcbe4de140a7bc5d4ea657727e266a71a8dc9967b4d9235cae099ef060c0646a6d09d7874dbeba0adb1dceb578da1ddf69e653bbb3118194977ce3486ec65f1d499bd91f753fc7a04ec38b51d7c6f8e1b97740e08ca7869afbb986d9288b51dd6a7f167c6fb1960f54e67568e395432c957c4550fcd6dd9df3e3853fb6a07e4172cd0cf2ecfed08dc088ce3d188cc4fde6c6f31}
\pessHexLine{2d7452ff581edb8b4ff76ab97960d66d7a667b9e32db2d91ed3f2c63db005eead422ab855489d2747523b8acd2b4ed069faa835da87941cef509dc5c05297e807f857e0b0e1f2a96ab2a03d325eaf7e1dddece2cbf6577da1bcd63d2bccfe95fde6bd2f7d84861b0d78fd10dcf6e337bd0e15c67ee29a64e6f08dcd004b2adb3c390ae4d5abf75ee0e902f3064352c302a92e84ae7d0410bd8b6fb5df3755065}
\pessHexLine{af06dc1ef2474dd55e714f0bdb75dc28bc5b899c7e3b8f59af2427ef95120cb1f1dbf131fcacff3f09aeb82c2a81feb35ccebab9fd5338f91c1f987c857972b4edadc03e59520bd6a4c9913650130d6373473f679ed95d923b6ca7859cb76fc7e9c676fbff41f917504b0304140000000800000021009957afa8060700005e1900002c000000757073747265616d2f504553532f42696e576f72645072656469}
\pessHexLine{636174655265736f75726365732e6c65616ebd59db6edb46107de7574c9f2a2536e3c8895b3870514b49daa2a91bd8690bc4708515399216a6b8cc7269d949f3d6977e40ff205f962fe9cc2eaf12758b811a7064513b676e672eabcc549845e87949368a64007296286de0f58b8b0bbf2fe33f940e5f6b0c65200c1dfafe126f1395e215e4c7530c8c54b1e73ddaff0ace3155990e10462a8bc314540c668a10}
\pessHexLine{49835a4410a85912a1a18f65bc9f14a020e3d4e8ccc210dcbb0ce3007dd87fe479b198619a08026c35a750977a9e4a307687de885184ee989a6831f3bc14cd5025167e266ecf31788e8999c2e1c1c1c1c2673fa2d06684c2a4d07b7ac03f9e470e288d33105a9ae90c8d0c861a03c24fe1c31c480c8ee1f3dfff7e844e427f591358fb69793cb7c3cf5fc10a75e1d803fae9b4daec57ca20e9fa81484c464e9f}
\pessHexLine{e77a4fe0008e4f60744710320ef3d0253027217af417842a4618c2c977a0c7917d921a4c4025a0313520a7fc514a99a60c45777059a9db83c28405a57bf06bb2fc4c4ef7e03d6a3514617855c52a52ea3a4b86acb419acb33258d77897d29bdf893e4ad3b34f70d6854ea420a2448e993e60849ea0a1432f650c7133622fe52d86afac9a7adc58e34085089d394768de05aba705b62daa6765546d6c2eb7d1b4}
\pessHexLine{326043911027c33d6bf43aa4118e29680e6b99649be5934278dd212364644f39b85d72bc0e96a26bb9bb9cfb5126a370b7e45fbbcfef418317b718645c0cbe55bfc082eb153ca0b0b492e101492c97d9354c30e67626dfcb78426e9555c785d0a8b92c08e8b8ad366b33d46b6e0bfbb7e316ffb4141c17e7557e4093a54b19da29375f9404a7c8d6e3dca5608b9877ce486ed28387f0b8bb453db669db2e6e6d}
\pessHexLine{446d677ba543c6d24811ad55e2d0972ba95623c218114c9b1928e21f1653e4b7588bf89af553cc653ac5d02ffee019d2751948f2a9920b0d88da86b2dd97e6340cc9d81b2c064f3369f92cfd19ef7c670d849063ad4c4fd8fe414b9296d0776893177212238b369aa4cd527b6faa299b6442875fd4e7283b37d47db999c187a4c8c6e519bee5aa4eae768bf4074dc7defea228a61f2bdcce604958ddfa03d446}
\pessHexLine{8e2565b5b31298eccc023a91943902ddad011bfb92835fd0fe86e17369fb95d077641626822060e033a58848e7f452972f825140d80228f7ac8aff83fc5c055e180403b046747913dc87375399d2be17a7a86f04bb505b02c93dd48037d489ed9b94b69284962e52af718c9af73f6a158acb05525a01a1348f9a08dcb8ce24525a16c92dde2035d27c8badbc4da6dd1e8b6263ce96a576dca47fe9a265f6a22f}
\pessHexLine{a5de5515e1eae990ba562373c55eeae77894c9b4c4b67d8dda5c8ffe49dcbb87799bb64afd5018e1a7f23df2a98547456bec7559b25979b5b1d2eaddc6125c180cb592ac5518239d9abd8516d6acc4e7c8a77471b6c26969695b1476098751940e69804f687b1fb49b67e3351cd5033ec8d198f38c7f83bad15a827bac45ab30d9cd7c312aa66f8863a0bb8dbebbe0d4dafec2f96bcfd75c86e4e3221d9927bb}
\pessHexLine{106d15796ab79ad2a221ddeac8aac7f0f99f4f353b174db08c832c1e2b5aafca63cf40cd7022bc66cdf136c2f9ba5fd15914b6caa6a8774455b1c13c0ef97c5d2538cb38358b8ed0a3364f344e24c9e87b79a33253b9f1ed566e4c0535ce29bfbd47002be3f15d8969a776334bab604a9984659a845990a9c2c733e034301935fc8b8b53286ca07ba8d26242bdc8dd7a80ee8dbc4573a78fdd9ca85d7d47910a}
\pessHexLine{aebf4e3d83fc9d040f9bd39f7e80b9d2d7c0154e1b2e59a0a2bb58cd6829a31ddde2e06d12c9401a08310db44c785858fab70c0567952d9b96e568a7d43ed8a9940b226ca4c29fd05ba0c3bc18d2dbabda826aadb550a413c8d728b00f8616afb3deeaee0676e7ae9f09e3cfb288c837a417da42966a6d65c8290cb93927f4ebba92ebb3ccbc57f9ae81336978ada838b59fb38cb70fe3d60f9f9615425653de}
\pessHexLine{3c8c53b4af51845ea2e5ccee5f4c3411b8cd25a4eba36675763b2936908257238cd4bcc134a7f005eb4b87f67bb1f55ffdf097649277b22faef8ae5fd759a3dad1d3a787471bd876583222a2fb5ebf51f22de5ce87e63bceb15c2c5c2db6d6c9465f5c1bc361230eeef6524af7cb69d7dfa6af55b537af848805a1bbf5ccf7a0bf57815c3d2b2bc70946926f78fd5c342f6ae63f5999623426ad73e8301e0692}
\pessHexLine{5208fdaa55bfe3913377ab224b32c6134a63bfd11c1a5d9a9109912bcbbd8c0d74d229e9b03816a2672148a5b5b40b3d0b1293a5b65c4afd76993aa6f0b92ee7dcb7f55f1ab0dc4d3726cf8df5e3e24e594e7937e1fb5f309ec6c2de0b28abec59a7b2971d7e084f784daf859137e85ee5cf93c76d21ad4763b105eea8867b62c359d2326db4d49a09ee866023d12df259eb9485af2e8a65233cea7d7354401c}
\pessHexLine{d69b62a56587165050bb7fb5b4ded993e7d422ffb78e5669ac8fcea3cd7366bd4dc31aee90b4d0de9ee6736823f1e8a64bb7a64dff33f11f504b030414000000080000002100d7237ebfbe050000c411000027000000757073747265616d2f504553532f42696e6172795265736f75726365426f756e64732e6c65616ec5574b6f1c4510becfaf28c465267877636b89891d233024820328b2b959f6b877a667}
\pessHexLine{a7454ff7a4bbc7cede228422b821248edcf865fe2554f5bcf791d810812d79bd3df5fcaafaab9a42a795e44150560b29121045a98d8397cfcfcfa75f69c3cfb8d59549f8f3d73ca99cd02a08beb8e0af4b6df925343a9627f593d9e4a3e06338d3954a790aaf2a661c371392565c395854e9923b0b9936b0108a9995f713043fe41cb877c0169243fdb7960661e1fae02a54b379740db7c2e5a098ab0c93908a}
\pessHexLine{1b61d1ef1448bf345a6781e18e0965c1e189a138845a0253292cc50db7c0206389d366926152b02001d00aaeed2be3c2832b15cdceafa73e9c441b2d253302b5129473de64a255822e38d824e7849b055bf2446402f3158a648401eb98e305666c8f033c5941aa416907cc5a8ed83290fa96b7eed99202c653b310ce10268944419160864c2eb5c1940b3b0d26b32050ace0b66409afeb73ea316c2b744ae66c}
\pessHexLine{10e892abfaf9390229a470ab172820d0e3f8f4a5d199907cedf46b811e5c926fb3736a984af2d3ba30fed17718fc7a00b3c904be0494e75425a11c5fa2ef6151f7c0f0579530541ca5f10bca755dc26f98ac98f385c5a4539eb5ad102a3882bb9fff88ea0f383a8103b8a2e319cca380b0c68e2d1af1187b74a4b20f77bffed5da52a4bd5841a5322dd3e6f418a3c0fe80ef999b6230b1e468e41662fc0d5136}
\pessHexLine{c54aa77cd3113513f6e5d057e7e50ae6de2d05daf80c60ec15bf9b5bb8b87bfb1ba0b7b8a8e4251ef591d0611d496cc43277c358202409bc09a4465296cb0c1d0de1287559490f28096cc1b28e8da2dc7f028fc6b1b711e7ec86434e4ab5a4c71c85e7f0c940aa952be884222b741a4bb2d5c78c261ec3338ab0974f5b79ca84a5698c7a948517d1055fb22e84b215dd84c5e37b108df0c9156ae25d4abca9b8}
\pessHexLine{ab45384a2022cdbc6c644e76e1e0eb440e31c4bdae58c7eb4da4b429625515c7401dde17a221c4d8623c7c5801eff70c6fc1948808c2a659eaa7b33e100a9e620efb2646993fa3b52a593c0e1fb7cf9eadb7bcef2c42384e9875c3dba246850ec77134e6ba36d908e26ad4086b5eb63661ef0fc9db917203425ce36073bc7d7d26e47a1c136683710b8793c0ada21e00d23eda89e84e18afb035fa0c94247ea5}
\pessHexLine{8973d1598a95568a2fc706f700236e1facd9a4abccca52ae20a4dec6dc4596ddfdf406838ca6456982a11fad50eec2877f3960194ff3718fe09869f4eb97832759a5b0838fe0054e2305279fd37d3859631f8b431e2e468a97356dd783988807db971b9aedac282537339cbc8a5b0b9ed5bd2b3f1591d8b51f7b804a15d2f88fdc282e83859f14580edb133bfe6dafc01e8e8544567e3ab703a201ae9dda9efc}
\pessHexLine{5b086aab71e77c48ec21ebd2bd7bfbbb3ff3e50b737a70f7cb1bb1e7098781681f94948987eebc643b4063c80bfba8e6a16b159bb48e80360f9a673b541f8defec377850db69ee7a5827745e3029bf1d24b5dd5a738c5f87c4c6bc25f06c4715654dfb6cb4cb25549680f669477d8776ffd6777f78c31bd3fb4f0e3f3b3c7cbc7fe8efbb5065e54e85b3bb013b6c8bf2688d74baabb9a0ef5bb38fbdfdb8de8a}
\pessHexLine{fe01121f0c8787591bef000fd56e3a8ab470b7bc01e60822cccfe4f6d88f9b4dd521cf9f4033f7e943670d0be14186a4379e376d685b4875befff4c9d3834fe7f3879679837f6bf2c817535c65a9a15180f2a2b517c3ad73deafe762d453ce6dae3140dcb6977c629da9904a0cee8af56513b4b6230df1492e2ceeeeabe6558138c8bf0f3015e096bc449ce4c4078f31c995d285403eaaf77d70023767ff2291}
\pessHexLine{49ad8d7f9d88ae471c831b3fae4fcd5eff7ff34bc71828716faee9d865f7dbdbd46a89d538abd4ff4c36d1f4b47e4d6c0dfbde531e948e43de9147a279968944e060692cc0fb5b371a83b5494cf701ae6628be8ba3ea0a6c07f1a1f0355cb28bafff7b8efac0bcf3afea7d8f6a378b1cfd342bfafd3c1cafb11aae284643433f1d0cb97f69580cce3b0acfdf4fe10d53e6f7634aaed277bcf3ff0d504b030414}
\pessHexLine{0000000800000021001dce7faedb0a0000a02c000021000000757073747265616d2f504553532f426f6f6c65616e436c65616e75702e6c65616ed55addaedcb611bedfa7e05da57aad2041af8e7d82d8ae5304707c9c18680a181b81abe54a3cd6922a25ed4f9302bd280afb3640afd38b026d9fa0f77d94f3249d21298ad46af7ecda3e690a9c1f891c0e87f3f37166765772d1966c32a9da79c933c2579554}
\pessHexLine{0d79f1f4e5cbe4b19425a3e2895c55bc646a62e7685992af5a2a9a76f5a8cc139c968289a64ebe6ae7bc79a1f88a377ccd92ab8a29da4835997cf68a6d2b59b319b1dbd42c6bb8149389a02b56573463e196f8a7ad26135931e16d362ed764c196e437b461bfe6f5b5e4a221df6dc805b9f9f35fff48a26b78fa9c0bb289e10189c886dcfce507f242c96a42c8f724d992865c7e0a7f6edefe8d6cb862e4da4c}
\pessHexLine{64423624838914e7336f9edcbcf9c7c882462e97b2e48492b95e959a9574b8727e94d5a42998546c457290365d96bc4a33b95af987cadd59e2e0845161279c26ae490ec35b187ed9d80517202c217942abaadc3da3735692087701da6d4c2e897d8e020a98b9b824f31daccd68cd6a9283b84da1cf6d15c8b6346bc8377088478b8562759d20a7c7bc31e2372432078cc9562f73ea2d325cafa502ee0515393b}
\pessHexLine{ae6d42615148ef6f8b8cbfa495e61d8dc8e30902e7b57c08394a191dda601b5b0635840791a2dc915723b4d3803d8449da29472e53c148f49c25f50ed454241fc7b38e655502015fd6f6fd3fff3e53c976915a965ae3a17f16740ebff07fbeaffef35cf6167bd86d516366e73b31cade2eb759a65f709671a6a3b21d5df4c91dd9d42145c9ebe6005240d0d7f0f60c2848643123000dcd5203c7cd9b3fe5f0e7}
\pessHexLine{8d069e7a7a2290d40dab3477b3d528940c683c30e162d1eaabc04ee54cc0a551f23f709103b0388c11bc448ce93c3993022128af092ff69cb7dfad1ea0582f1c4a97da656a435e0db03647a90bf817cd77da7f626740632dd8365ab620352972144cd3e2a6c98aad52140fdd009ee10a2872d82eedadc5e07e4c17eeae02233873c90a1eaf2a2210cb053c0bf2701fe4afedc475b2a6656707673d644f805121}
\pessHexLine{f64de8f45ed0352345038cb46f454bf0bb0296c47e5803313e696fd6abd05e8d92a4600f2c870289e0b8b97aa472941045d2f35ed469e6338d12c50322572ca7b193212311b58713b19347960b9086d03b910798ef4b63ae35d09bf339b46203a907a009deff7a7e4e1e3ef8d4f07a858a0e553c0595ce8cbf32f42840a2cbe3d4535400356bb65269e83a6989fe3b9f75825eb7c284916530dfa5466044f90b}
\pessHexLine{9463447498bb8dfde4a3fbf7c9d335533bed570d5b80caeb46d9a0e535a98a5dcd33480a77c4f9f45249c0ad8211d93655db10c572080da61272ff23170699c9df824878ed2201030172b45cd115f8faebd807b562a303e01e90dfbcfdbbc3b09118e948ba48e9a3c4ee4e204e3647e2a4c7a72ac4a64d884da2b79ae56c4cf399462a3c1878168441130096f15ec490fdabcab29912872a00644c58cfed1628}
\pessHexLine{6b65938ee1ffeffb4977b78488039220ac19cf47a0eb5ff291c50875c7c8b58b5c414cd6ac84b41e3c04456ff1016e454205b84c53c36c4515c684f50998d3ee609ca98500bf3213d186cc650babb4b963b229986220542d5b057582b5310c3454e5acf1060c455ae29879d6d1ffd0f0732bd21cb9983dd039cc28929a522293d54edf94df0592203c233a1b29ed9457555c60d6628a067361cbc40811bb77b3}
\pessHexLine{937d1f81b15b50cc4ec35cc71aceea0fbaf375b816f7277a22176327d2a7e93384c1e9e261eaa0f7316b9215a6c05657c60b7e77f53559f22d581ee46dc12fe15c5203c182d53c17149da2b77ffd4017931208947e2714d4a45843b9600bed1dbdf4068bebbd231c905c177991f60cfd8845a319b4f98bffac43f5d56c4ad229241d10c9a64201735f10099990398d9d0bc5917577d6882fbbc7ce3c787461b2}
\pessHexLine{a0ce38c0839535c3ecd443c26a975a835600124cad414f27795f90911918e43e0ce20bf7a30006d73066d4613207c52884a891ffa8c4708958daed2091c05485ebabdaadd204efe0d8431f7657f3dabbbf500c9daec13d2566034db22dcb526b89f31d3eb22bad127be731da0d32e0a8589b3bc5e97c1a6a5baf763abb7461b1973c472e44ad80b1a61ff89a95dd72d98edc521dc93979b444273e96477bc2d5}
\pessHexLine{074ae1db106feb27dc5de27741de8995571e92b3a3cee9ecb4aa1df7de2b0fbf100bb64da18e6b4af6542c38154830734cb1a0a80bb9215bf48504ea9a06ebd64e3eed20977b52eba4091cca0d7820eff1d696eb7629b26e46573960c520b3e0a4e01ef538ce48500e1286050e08a257ef87d6bbc4d4b1baf12cd7d74517d72e6ca32ad6718028318cfd6e4d0a147a9dedc7810ae341edacd776b57378b84315}
\pessHexLine{f46d870eea6aa9734ebb647abcd2763e9b5b1e8700e9a472fc3882c4b761cc49a5fb07019d20f5f5249a790edc55dd70a3485375cbc355b7ec6b769b2423580fa26ed824b32f9e30bc6129a4a883f01e745c8c729ce5222d98d73a08a2c81d0d8310d2a5bbbea46e4b08c22ce07687d9cb013eb0277450e5a4804bb508d1e93892f9cd9650e17443773fb9baf7e33f4c95fe4f2c003115061f3f2bfa86d7dd78}
\pessHexLine{32c7fdc0b1ed8747d85868b800bbdbdac186996219e36b60aa9d02af3f5d678e54a183c683ef1296d7d94e61f11d17447e4564e83ad326cfe5a2adcef4a0d144bfc0d1c08f02bfe9b1e776f789c2155bf2edb743f3bc07cc6ba3628f42f61e46871e66cb0194e382d04e929b376f81705f8d288cf13481ead4be96c02ec5224e3e0e3842e9586a8b1c36c631669f846d95c0b9358db47d16867d16e95d18ed1c}
\pessHexLine{9c840677c420824690a82f1e53cf805e7ada25727352c00ff3c64dbea735e88d1a747462830a406a456e7efce71c820b7fcd8712373ffe2bee2fb4930374d61fd8d67dd849719223a8d1a0fedb3b4870069b696a2f88c684962030fe3294f7986ec1b58ce911790e1c8c1e471e0137fc4448616083ce4b6c5a2c49663e6ac6de0976f136871b9487da92078124d2b4f1689345e7b37d8792dcbb478669328e45}
\pessHexLine{3e519c28b666aab6cd98c74c08d634bfa8cd195a3864a524de934ba97453062a180c6422287e5e4f36522d2e08d3cdde0e3c275464bc2ca96ee39929a978ce052ce3c2f671b00d8cbd4d40d74587c521e2764a4ca981923bd4e5b042d77bc390fe4ec1e75863e1dedb9132c4595a6bdc2f46ba8becb4920438d15af7c4bf6e8561861f38f5b7b576e06eb7a913c1367847065c6933731d17b8128f9716e3ae71}
\pessHexLine{b0d6f0e2d544aabee65d3fb84bbb062d7ba3a98e89d7bc093e0eb37b6b00d5458dcba0fbba6b5c5ca7643cafa798ee3413631623552615640456a82d3196f7736fe7855ddefdbff7c25b5a7686df203f3cc1654793c4c0edba48f4177a4af313edbd7ac52fac074d02c71ec0e4b5f962cfcf27d6c3e1d3f4d8a7415d43057e967bdab49a19d5a65eb5ec75ea8d6a5e23dab379ee5daaeec4cc75b4eb7950cf61}
\pessHexLine{eadaed7646f27a9a6f5b3c1ecb63ed90bdea0f40f1878b880ef91c4ce9a040ec1c336bc9440ed9e35d661286f280f2122b0032fd15f925b0bfe73ecdb153615fdfb4eb0dbc5a02643809db35fd55a621df100697d7feec0abbabfe80857454b4e9fb1f4cc6b8ca5a7ea7c101a7363951c7f09042874636a2a57014d1a4a69efca98c6db512da5b0bf244829633aa16a7d8bd0f09c3701a6ac21cadf6c261e8dc}
\pessHexLine{be0007d4f3b34b028fa950175acfa55a61c50bf9ed95a240fd259cb84cd8aa6a765f08c8a22bfcd4527fa5d54253bfe2b790934895bc46788bf457649fd11db0079380872336818cc99cd6bc7efafb96afcdb7c6f457942cb3f7e4e5caa1e83d13d851e41c771363e22939155d270015a35f01fe2f504b030414000000080000002100ae53387ecd0d0000b932000022000000757073747265616d2f50455353}
\pessHexLine{2f426f6f6c65616e436f6d70696c65722e6c65616edd5a5f8fdcb6117fd7a76050c0906a5969f3e8c4412e8e1318706c2771ff00878d4269b92bde692959a26e77ed14e84351b4af05fa9c3ef4a1fd047def47f127e9cc909248adf6bc77365aa080e1d38ae4fcfd713833d4a65a76a50882bacb4a9933b9a9ab46b3e78fbefb2ef9a6e34a779ba75ccb2bf1cd972f2673ecf059b94e1e56f04a09a55b589449}
\pessHexLine{fdbc911b89abae5bd288e473de8ae409df579d360b4f99ff1bd988b3e5b2116d1bd879bc2c4f13e786f39367b568b8ae9aa30b7ba17ea5a4e6cdfea16cf20ed4083e3b17bbba6ac582598d5a916b59a920f8f0de07c1cfd8192ba506da2553645e96830cb2140d5b550dfbbcaa4ac1156b75c3e5bad0f74aa904ab9b6addf04d1b048f785eb0b6ea9a5c30a9605647c45923f8b265952af74cf0a694406e0bd6}
\pessHexLine{6a19574bb66d80238e0ab6827745c0552ecb9227ec4521d85a2854552c41b05683384a73206d88f15c7720ea6f63f6f0e9b31731917b51ad56552903877f9bb0c7baed35123b917724165f3702386fa52e58d52ca5024b31deb672ad3660f5a0151b30a9cc911b7b259a8a6dabe69281275ac30b1e7a19c415ac00f13af85fc25bcd3615c8abb7321781064554b7c940ef6a3563a03609ee7d18048a6f445b73}
\pessHexLine{18239c5b6b3fb41e0882aa16ca717310f02c6bc415fb4e838158b865f7d99b3ffc3562f71fb02fa562e147ec7bb68dfa595f1d4cf241c5b641b0142bf20c7b6de7fd8e85129e90dc36ea1f70ad83f60420a34bf1482d2557f89e4922845e3f4228dcc1b3119bc8a2aa4875975cf1320138e8cf25d8117f11a95529eb1349d9c7a98c48016986a49e8cd82e40b7c046d990a0a97899f67c4f6344ea49b663b362}
\pessHexLine{23ff66558e4c906f2ad505eeb72bd7c0c0a0530483e4f1306cc40c498d6d44decaf60103d06880a16417ac805f0587a9802d18858db16ece9ab5a734b8f7b15a8a1d4d6e215670b36fce917a3c3b359d3a73c1ba56aa35b099e8a25c255ea348d65460b6029e257bf3e7bfb10b3495b139fda64798fa00245a750aa57ff0292b8cc28e7d0a118dfc5ab47a2a76ae6b5eefd87e7488e5f9e64fbf1f3c16bb1eb2}
\pessHexLine{8f7b94067fef078bf2ba068bc08a04e80fbfe170490011d5aa0705e063343f3c65fb348700dbb24292ae9fc0f661ecdfff82f0021101147af3d33f640ca36f7efaa71930ce42f9b76089bfc31a1281551bb1e63085b166cbce9171cfb2d4a9de56695d6d017c896c9fc050c3559b96000d9c0823f08c13d206e3310b81de52e472292260154531d165ec18d5fdada82e265be770775e1cdd364651f4c6050b69}
\pessHexLine{213828028fc815bc813f0c482bf64168e7c098285bd12fd90d7e1b1d00f469a53173db6510772f888f0b792410532089d90de01f4390172904ea7e23588b4e16a736bea4ad28576e902199d0b1480610652c5a2cde977ca74905385636a8d0c35391b4fbcd8615d16120ec23e56d1c7a7dc4bd999b03e6a00b25980a9aabca933267fa36722299af796de5cc23fba08dc0d6b0566c6dc41ea4fcfe7bf39cc3f3}
\pessHexLine{3c4cf382abf5f03e043afe6111cec6eb5e96888e12e24966d03d1fb2656aa3fa2d82faac64832ad731349b6e98fac9c79f1a19ce07674dc383361999eb2aceb2db39cbd21afdc57b7f6537759c811e871f77ee9881ec78b479173772ebc63b77ac4ca72fcdfe17089898e45434708b06e75576142098d4b55ad44f30a97773217a117e6581f0e68f7f19123ae71918ffc8ce17311ee59f5290fd91ad71e43ea6}
\pessHexLine{65adb60303037cc7429c91d0f1fe8467a20425dc0cc34c4d615c282f6d5dc90656439d54c1fb8980f3c01df8dab577efdae511e51ec3b0a5190e2fccf49d9bee2d6d0965864c3554ca579891eda87221e5952c51614c38f127906dd99aad5b260b7c6f7212784e673486da4034ad97f2a3a5da1bea4a6b929e58e8bf3780d9cde865866fa797dd4e78ba22ab9e798ad3e2a94b1776b605fdda458223edac0a2d}
\pessHexLine{98c4474e44fa3802c8a267608c3d29d8c7c5a943678d67da87f7eeb1677df5b914b628845c71ac446338e4a10236356f8b1b122d28502daa3a4b9c9a439c686b48d356f048e50483a2922a3aacb05dff6a27f05ed9f2ebba4a2aa0384a5b5a1384af4c50b0d1a08f0d93b83fc3f6e214c65ef03744347074d3071bceaf4ecd0df5616e6827347d25a7bdf075e5c42d120152f926664e0833049dd88bb36c5a57}
\pessHexLine{43b44de5aa9d0b7e31267fe4f4b3b956c986ef0d417809ce244501520043dc1a3fa81f4ce7847c6b771140e5191c87aaafecb78568c4b05f34078484708874a237b8d95a8222666865307e51666c57350771cf19863717b6643d3e6d291a7985327f819503cfe0f07969e27e55427ca53682c54581a22b2ca1a2b1e2565ebb01ab293c09e3a162c2ba8a5a03d8333a4ecfa7a1c0fa0a570e48056120234edf42}
\pessHexLine{c5970a15805153d09a9538d92bd187f2dcadcdb1cac4e3bcf08f6da0171b3a0b6c1ce942b630c1d4859ea04efbe01a7d67ba0946e2691b01b33014c5442c5b02431edd8b1b6281fe6a302104e257283e14817072aa4a616fb0d3e85a869e100832c494275c55c323e013b8fb269d6f0181381baef382c1bae118480620672845665e5a04737c650b09ab2866853b83d504b1cccdba832943fedebfcc229b4d24}
\pessHexLine{2ec68f2eefb3246f39ed6d6c5d0ead53387196250495bc920aab68d0e3ece917d4cb6caab245480b382768876323133b9f5d1be03934f4386d5b136861fc6f0475463ba904006849d1015c58177b730e8c3162c64d1b2cee4e71d1341b7bab77561cc33198ea7c3119c1029a06923eb50dfb8d83fd84037fcece8b19156bfdc0e089e870aa53eb7a3bdccc5f1c40e3fc3d51ee1b2e73e4b21b92cb06410fc138}
\pessHexLine{563778c481c9b0a0c223f1fc3d9a88b219f4e8795f771da77b9d8e961473387aad3f3fb4153812cdae9a91f36df61be227c23e2d855aebe254f487b455601c9448ec52ecdc7d349685942cb89bc18f54663c73f20024b9700f6082fb74cc41e67468263079e98ec182cfd0e41c9e254c73fee6813a7452383f531bab1ec76c33a5f8e09f838a7c384068edf196caad8c3e1604f1f1e43c1e6488bd66d881c7ac}
\pessHexLine{4ace217e031e43f7ca67120f88f77a8533a81fc5ecb7e908810b9bf2f6d3ed043f592d2e9cbee6c0d6a9dcc7dd7b58d57b47208e99f2cce5020ca6407e4f163bd146d9fbb5514ce9091e1829945a55be38a6efd1483d32e759bf4b1d2254986483723786ad03a9a9da838c3612f0ec26346de077c9fa81c454a9b70825245e58e474a37c7f06760f4c3e71d855f1e20b4c3335a2b3369c4692c8091fe68267b8}
\pessHexLine{521ab2612c0bb1921fc263ec94b18be02df87190003626a516c104202633dcd7e25ecb5762728bdeee95e6bb843da2accf2d0979595639b54928512ff701de952bb16554d599ab68449078d9616ee95e2c533dd9881564a1ba02384feac6e7e6eade388e3a6cfd5f14d3a924b111335698f787858afd62eccc00062e673140fdb7711110bacb7e19b14b9f527849afe74a0b9b4ac3749707ca392ebfa4df63bb}
\pessHexLine{017f21a34b3ab34dffd0cb6749f034c67f09ea671e53277f857291648a4d268b6832edc56d8c3779d859b3500cfbb234c26e5f2faee93b0e43b39af5bd9b6f3bf5ceea1d6b951e2ae9b54eaf57d34cedbb67aeb813f5fa668ddd88c3c0b0ff271bd359b9a37a8deaf987b875be6caa8ddb391aac72583782856a5399f897bfca5cb252bd8df6304f9ff4368337cef530051ae77e1bf5486913a79a83d5c82d4e}
\pessHexLine{c1bd259deef690352eb83ebe8d7a0d4847b59d36980973e3bc619b9c60d82bbf6b4cf10ce3547121d4d206b6319ac593d333dbf75d0bf1f1355d0b1874ce47bf61f1b175e562e82758cd2f3c84387ba12f93fb0f68b002164bdb10a64f73cc9739631b94791fe498f2989804f45d4e23d6b0bd4503daa9bcec96584ef3068eb7865344856d47a1b253baeaf2021baa9dc697f8410f05c6deff76ffa679d534d8}
\pessHexLine{83f3025bed052d8861af67806177a505819f41cf42e2921c3839e8fa3852e3b53b01d5db7ff87ab6a95efb0df5addf50576e4bfd33daf1c8dfee7aafb56ebe59184ef0832f16fa19afae3bc07195d5d93da3811008611ecc19691015395d756b8083667eece51e7db950bcf27bf0b270b197da6de4ee6bb29f952d75ae837a008cf5e22dfd6f5dea7bd2af257f8eb46fe34263344b797182373d8bd28d891164}
\pessHexLine{7243625c5aa0506ed1ec46ec21f2784b342e91d30005316cba2186e626b5c1cdfeefbf37345f2ad2e7867cf8187125150640372bc2cf018f74b80ca9de47d7de2e9238fe4792ecac5c5700946283f3924db514254bc4a6d67b1652ba6cbf0ccd39b036edb628d195fd30cfde4da2837cba0975fe2450b986416aee32f12273dd228d709df42639cadc2e8e12c800e1d4f0b45fb70eacbda1943e596c4fb8f7b3}
\pessHexLine{189e10c6b95142441e562d4ad42c61cb9b7b408b9963f77d37bfe0f398c753d382e2e92049ccbeee4a2d5b61644af97239968d937aa7ee9f2c2597ca78a56776dab7c2dc953cc752103fba2985ae2077c26fa680079c169bcde298b1b951ff7697acf3a6a742e669d56c3048c069f6ace110c9be463819403c56b07bea4668ba0eb4ba84e38a5fc3d95635c9a500fec7919df156b68f5e76f2ca7c33b48bc696}
\pessHexLine{cebbd23abc268e6e7b476c7c3481c958e74e0033b1dde29dd0372196021a8f02ce6ee674ba060ce7228e3e1d9da9166c28789703097de7e3c93f9dc6cc6cf24d73dd54d8a305a4ad3067c18bc9e9c7e2563c5d4056d8746a9255b95b2ccd80ecf27d9cac96a7395927e1e8f084a533d02c8967e3e198c04e920064606cf38886adce9dc102b31b9cfa3e26a1b0bec3d7bcbc47d03759e8ac554c56d28789ff6a}
\pessHexLine{c239b1e1ff435c99c9939dd0720d088c03e28312a076734588f2f891d0ec57faff01504b030414000000080000002100f83fd9f7b50d0000e22d00001c000000757073747265616d2f504553532f4361727279436f72652e6c65616ebd5a4b8fdcc611becfafa82087cc58b354a4e4247b03eb6540885fb0741306b33d6473d8233e66c9e6eccc6e04e420089b9ca200418ecac180ed20175b067277eef27fd8}
\pessHexLine{5f92aaea26d9e47076766dc106bc1a765777d7e3abeaaa22932c286339182ccb59ac7c50c932cb357c227414ab99f74068e17da4d2426aefbec8833d647ab394dee76a07d5dd782e67b9f0eea9f9674b990b9de585f7854ae7f684ceb28fa548bd87b198794f84af95ef7d96c8b9d8b1b725a1dd06830f9fcaf5322be4042c712171364b07839b07bf1afc1aee6771ac0a1c3858e6b290f90a57812ff27c037e}
\pessHexLine{862383c193481510aa584298e58988d5a92c4047f8a852a5e501720b72edcba200945ae6a1f0258834601a3c1c0f557ae057e740ac420d619e25f0d8b002bff77e0759c8f49f3f7cfc18129196859faba5f6001e6908323c31cd34f8b150c980e872913e3b98c599ff0c02e967a88042f15e590e4a17705c8a542b2db45a21332bd4f09c04c3a52854e29154d28a998825a084c8298a5bc800440102e2ec0456}
\pessHexLine{c81feeb78ccb02b254328f2719fe1392cc66b6f0702ba12197acbf948e4436c43c97c8f489d211cbd588f41b52e64aa242b23c50a9d0c44721e90458a17603e7e862cc8a4cc433ab729434413a8de217319f345081244937c873a0725c56dba54c887e591a96bcc1c1cdc1205bca140a1fff09c0c5de60908a44164bb21dd980109e6feea3b206038b18f888f77dc8a61e0c5622576286a8387bfb2dbcfd0ede}
\pessHexLine{be81b7dfc31d7882b87fef7933fdf481f455403f1f1ec3db6f279d81efba036fba03df4f08ab07f004551fa842ab14655429cae5e8b740ee497da5f400e50c64d8201b8621f2855c5ebcfc3b1e3882e11a363c32c2bf9fe7d912ee1cc21a2efef22f1cbf38ff0a427c3ac4bf1b5458a2f4bb90013966291e11e3f8b0b04a25fb8acaae59a969961069bd914c6ec52858328be06678cafe74d612f1399ccde9f9}
\pessHexLine{8d79fe1e9f7f7ce910bc793e00fcefecc71734f85d4d358c98eca33265e6bc47864de4e2c797235e328c8855a4b938ff33acc73087212e598f505db8192a7a3d1ac159a5dfe7760d3e34d620e56e46ada17a17fa87e60e61b6c1b53e4aadf3925c019f7ef82f05983c83481ef3c6728d910e22ef96611c8747862c3f81a7865164d1fcd8e00fefb685d2a765329339f9b3c5d14c6e32340439b9ebc82b8e7920}
\pessHexLine{851f41e6fbe552a1dbb4516623df16c40ad22387728bb38b17ff20b90a0fa34e000748e1a944ccf184110fed829ac58d8d57143162f2f64085a1cc658afeaa4c6c207fb751b40ec71dd6438562b7606428a7f2788acba73c3fbdaa48d6064c1c428110b8387f052bfc7b0eb5706318a2a4787de0cd805b9629b9d61fac87ad46a34a1db71aab4718af21625e2cd0b6f6bc85cefa255c61e36a4fb0d05941b4e2}
\pessHexLine{c7dc045d7b9f273299f2e65eb2440a13572e5e7f4df0a1ffc3f5c5eb6f1cccd9658897692ca774122ecced0a674fc35e35d76c657623985a62d2be2ecad994225cae6630b51a18a3feff566d490755b6e2df5621504c70bb02f300786a0c6281fe90b9b53612be9f957857e03d48a8d6269e2e32d40cf0555a341ed1079232a5709385d37a550f44740b24d6ff0b1a7d50ad42a22df4e0ca8bf37fd3c4a10ba9}
\pessHexLine{1bcd83c687c66790fa1bd06d0fea00a8a8c65ce5f102b419a319bd71c43260ac1fd5ebf415d6e99e758697ce3aa3331104d65e29a3b5717d183642e04e651a667160856e23c4d9ce3501eab6469c619269080f19e7885d2b225e893ad77b1d7c28aa4bb2ebe9e47c8de9ec7682b4599960b6991a078b681361fcd7046703d38a655e4b9846a1d063907e62c8baaad856865d8b0b3137fc84d77654612826bcba}
\pessHexLine{e188c40e2b9e2aed338dbd3a76f2169aad2ad56e2fd9c157675d8f49d8687d1629f704ddb6298c17958d1d541a9426d128a12cc8f56be1ecc414e728dc21f19f40264bbc5b308c929178e4c3daba25eab70415e1b495c6fa99d4041c73b4437dd83c6cf365fe13cb65bca938926b5d4f9860bdae9f2d3b150af8cc4aa72622a30e392b2606875b50775523462636de0d02d287cd007c915285914b548b937459}
\pessHexLine{ddf685434cd8b22d8b9d7522e0f32afae1f17f7dd913f83a16d4b58648645103cb383e423157f348f38582fb4eac4dbb38a26df59e84e20b7980d943e6ea4055e91e1a85f252938eb6c7abbcb4b84433c6f910ff9479957ce1ecc94f6d3adace517bf2d3a2ef76b92467a5d9173b665f5c23a36d196dde04703aa27561b5af207b25b4e8edaf39ae7353403bffc2f11037149970467fbb218efe1a5768799399}
\pessHexLine{c5047a9e3be9cf1ad31937753639f2152e9edaa435165058d4fcd80a39e65df7ac70ef3db44b9da3b0f6b81602aa65f3aab580857f22545ae7da3ad322b6e44f6d8b8521ddf5c23adbae2dd3b8d16a8f5fdcadab6b4c981d69cbd932cf909aae19ea46408290af0ed011f2ce3d91328ec112b65cc3e17d2ab1fa30c1a72545f3f0c618f4ba45dd96c3fcd20ee21a28e4c0e68ecc6b6c5bb4399354ec89d86fc7}
\pessHexLine{46c7688d97e1f1ceb8e387770eed8530dc1d86dc1db964440958bc91576c92843798ba11b9bda4469409fe0d2b880efc67ca4453bc5f2446cf76bba46aa2dcafdb3ead1e4a6230fb7c50177b19467a2af66086497b208383009f3151cfd68c2b319be5728549350edecbd6300c4c6884848d8f7bf1658ba57867186ede644b46638a06f0010410d9633fce4e804f2140e759398fc0e9521da9a3b1298c04ba08}
\pessHexLine{e2853dc4cfb382ef205ee8b286bb3d309bf5f13654d5984d3c2dc768825e9e0d142de3c4b6e2c95a8411376ed638fc01a7225fd5c43412d5c487f0db9115f733d3c7b335732c0a5b06c14c86e4dbc236088586a3c5511d85ccac5dbc43b4459f70dc07b1a3558442b1862a64be14b191a22c0acb61bc5ee34222af70c392583150309278511147543b57c47d72852aaf051321951f3be4e2c94aac05f4300b96}
\pessHexLine{537b7875ecc06950a459aad091a1ddee1d572a5d0aff59dd89850ad188efa266c3378d47845d711ded1a7cac7be84f71ec5e96c53b0d40b0b841b29d1ab95c45901e58ca96d5c9460bba009b54de617b6adab8d7663e0a6c9045d0dee620c4b81e468ad690fd17f464936d9e568edc8dbf117b454b72139eeddeae862b49d61e328d0ab0dee4d40fdc70ab339a80a790d3a855e4c5191ec55e698a37439c4a1e}
\pessHexLine{a5beaaa2652947e35813fda02920d2454db668910d636d937a3a00d5307257f1993ffcc73a06adcb34aea2b578230c63e730b3cef07a0a1fbc5f153036c77614326e197aec62614c02d19fc5984f9fd4d58949c2d71edefb4bac3636de2d64c8c888ba68b4248f59d043d692a985f1ded0accb46b03577a39bcd6e7bb75af38ad5aa7af4851ab294dba256eda12bcb8ac74c687dbbd6352c44ca02d202c5a1d9}
\pessHexLine{2dc56d524aa4da1cdaa7ba2d70097bdc3d93c763daa4d17db18c959eaab0e8f0ba6bcfb690ebcb37723baff64d518c85117756f5fe3bba0e679fe0c25f321c94dbe100fef7cf2a163449436002e0c5ebaffb6242e9dde2a8507ab7c7d681ba31ae0e8401810f4b525a440ba8c1d91b1b859e1a655e5f1f2db9af16f12e0b750b3874827e7599752ab83e182faca339416ed10d72f3ca1bafe9756b8e32930679}
\pessHexLine{858ccd5b4855402efd8c5e6552c6682eeff7ed8d854507bd356cb2b502442edd05ed97478e419cf2ec6759c428bca78ee0defc25886cfa497b4038eadc4a2575f34b6ae7db667ee9f6ed4f6d8fdd4c352dfd0d26b166cad88f20738a5038712aefaab115d318d7d028179d0526c0fa58eecde55e74f5cd6f78fe047f0bcd47d4a57eaf97d40e86aa5ec3e9785b53fdb41b3899b44e706e04fbfb847f133ea788}
\pessHexLine{1f822a5f46270df6e9251ebd4dd938aa314d86c7e58cbf6fa87a766862fc692f32b39a2ebb8ef222a7f5f0a9d01eb5c5b99f8502a43e6adbbcd8337cd071791877a20846d29f85d89f12532f81761dddb702e16eb01af9fb5dd035e1907577379fd7da26e4e01e36cd7f946a39c774fe44920ab114e3178029bf4dae8b36f31d417d1b55b48f9194dbfbaef2be1cf526d0a4bf2fed4571fe8a3427f0267f8f68}
\pessHexLine{2333396a8ce41c406f3d761db2e9398695ec32284ce8a086b3cdd13764acc30ed11a27da239b5613159e3ab363061e3a8026f6c69094b1f9e1bc872358dad770931d92b9a5529f840e027be56a9518249230a9dc2ea65b9704f1acb47b49d82f520800fc250b020c9d943294a37bd3c55195aeb8dfd538b7812b59bbb8ed136ddbe58c6bed287a7bc5ef2ba6500b36b8091c40780dab4af88e8343530f9b62e6}
\pessHexLine{15d7c3e76e87a6f53e9881d3299b47e3e6e58341f1b0aaa1dbc75c628cf6fddd8f27b71ddac1540b6b86dfae4da91183b385f9f44834494056b9301c89e902d926f336b926b2f547b9b9aadd2e0f957b72c83a26b44d5b5dd7c64a985ee1bd6d7314207eaf0404b7ad702fc36bbb963f161b9917e686a93ffbb15fcd381f4579f06986969ba7f4ba2251057f23914a8929fa761e347516be13c8ef515d9f43ec}
\pessHexLine{cd7c2adfb892fe6ed44810cd6e35a22f49969aa20c8b279be4ec8cc8e63ac2c3fa5b23ef80e72172160a04c3a84e923af78b29df6c8e6dd663b0a4b7ed59924cae2947a7eff38e04d079b99bfff1ae6ba547303394f3579dfca222359f68767a6d0568e73b3953a6b95fcbc9e312e5ad2b570a333d3ed1febcac78377ed19f7df555777d55ed19a5503b1dab7ad7c1e558c9e5d88a36e29e4b9f3b1cf68cae5a}
\pessHexLine{75636f5e67f7be84803e56faaa1f39976d3b621c1ed6d7d3d597aeccd27d1fcdb9effd522777ed4b3febbda3d1654ef453c356dfba955db7c275ed9ac80dd063e81942234fcc3b97d6db151ae87ccbfa7f504b030414000000080000002100675bfb3e420600006f14000029000000757073747265616d2f504553532f436c6173736963616c436f6d7061637443686f6963652e6c65616ed558cd8e1b4510be}
\pessHexLine{cf5314e262c7136777132e8105c22a111151b0706e963369cfb43d1db5bb27d33d6b2f0489038ae0869038e7c2019e803b8fb24f4255f7fcf4d8de6815108428b13dddd5d55f7df53b59ebac923c8a8a6a21450a625de8d2c2e4fe743a3e93cc18913239b56595daaa64f25e296cbee656a451f4e98c6f0b6df81ceab386a756681545b76ebe17bd0ff7b73cad2ccf20d5eb82a5164c21057e72d9c83dc979bd}
\pessHexLine{58196ec0e263aa2bd59c911c7fdd2c4abe145b3029533130c8c4b930789a7e97bce00c65a29cc973a15620f58a3984b8abb24002324d1851a4d01b5e8e011e5ad35e8262689d4245254f7599017f513169e0d99947fe99de4e09e638cd351afc2c06a1525965a4cf81ce7155c1020dd988cce6e3e8e6ad28526ccd0d1ee73b6cd64acf722d52245e177834d8c4fb8542cc06dec83f7cc11171bbc5bd9ea9650b}
\pessHexLine{81482f1ee8aa14bcec1626a55e0ac961c7a42832dc26ba2087c09a6d3fe7acb40be4ccc0f10747f4278a32beec98858182bb70f9fd2f43fcfaaa52f413ee9e4600620939ae9dc0e58fbf82226214ae0220c348b0b128d557730b4e864ee2f2f56f24303e67b2e23082e31866631735258f614c2ecf30cc4623a7676c4b22159f6663966528b041957c7ef9fa77d4c6a5e1a4f0a8afa313b1bc5c13c16870b2b8}
\pessHexLine{0085e6a52567069d49cf7c4ba1fa9859ba369136c1785dc20077f49aafd8d0fdc4238868184568a42ef9bab32bf13684240d3aa3d5b0b6f114d418974f8893c50591a7b2ca65053257111607c1d85223ac7633c1fd0d6ac2032f916c052287d38f1d87e5066641f8d369ba2041e7cd9d804bb4442c8dd300b977ce9f7f406630e9412b79e156bc2a545c7b0806d72363386f14964b79889954630c5c4d8cdb3e}
\pessHexLine{853b70a3e16604ef043f393be7900b82f216acd49cb61cc30c93c6191bc32381d12cb95ad93c6105e66fd65f4bb532fd1525e41c98851bb55a77618f774a5657e39e6cb4a71a2e5ffddc64aa23e60839a114716916e6ce4b640cb3afa12c4cdc56a56a32f6041dd5656dbc979a9853949beb4a5a51c88b5e0eb6d1d1a83d9436dd955dd69cc053c47828285ab77fcd4b4d06121bf46caa346d22217443a31e8b}
\pessHexLine{791e13908424e71fd69cee43dc8fdf10611dbeb7297c1d896f0d32da89970ee83f1739b58d142cbea7517c7cb3f6b67d0b830c7f3d10d8115cf0387b07392d5efef0ddf318ada31a9fc1735c9ed68438bd839c1efdf694ce4c1fe3f3143e8285de4e7451495778216bbac7c0b741d485e20d6529a37160bd4797bbc2a723a9dd5189ecd7ac7bf666bdfd7914e64bcb7810ea4b1c3d3252b014a5b167a5365467}
\pessHexLine{08644656a24f87adacab06ee800fcd00196ee1f68e964e05384af62fa933a027d75e377129e80621ece3144f2828da6d1c3ccc4e779d62959a786c1d6aa937bd5ca6737bf8f1aee6245a5148e6bc233a042d52119c5a903f5a7578d021684f0f836e17c6361d8977bb678c20e6816e89ba117aaf085c4f3d9e8a776a0c2a5f84cad1a63d77240bbec4dcdf715a57e083e358e5d27c5f815bc618de7727f5a1cb}
\pessHexLine{573f619cb87474f77b2d6e3bcd995a7170875c16750eb8e13ee94c27ae1796619a6239ce0bb42c13f821f9d2d2172b571c8b2d816b86be2a5b71ec5a172c136982c379b2a0103678dda0e392b25f347dcbaf2738e70b2bce4920f732fd6e17f04231a2dc08867f45dc792e864f92febf2e60e819b1c6f5ad3eb3da663239d05782a1d0a96925e8bee6a156074d9f6b9ad0cecce8bbe786c12c97f3b77df683e3}
\pessHexLine{4e430b32ac6d286dc1ad65fee5b2eb0f7455df79748af14921da75dac3af3e7de9ffb0600749de9a125f01da4f7b0ee3bd6afb25ca5da7f836b11816bd03a5aaef700fba370077ee7623c2bbe56d0789f4dc39c2fa32587beb9f020ddfc76e69dacce2c7ffa7fe7cb061eef6ebebb64e6fd1f260d77604f6efaffb4ad0306ba12be785de283116e691ed77d6d3bdb7a82b30cab0bd7bd1833d1ed5d1fc1a6af1}
\pessHexLine{6e7621d57f336db28dd5e9d6be39f117097e2776a3e7f52bd9a0de4bd65ae9a414ab1ca13afcbd1726ee5f98a6eddda109de210766893ed01e275e2e091ba827b40defc4f5cd652831694676bf57847beef6def62280c889bb37a7d469db790220a3e6ce91cbafee9251f02ad1193e6c366feff962bff2ed563891fdedd785b86f430c13dfb1e7ed1c93d7f54e49a19c2ba20855bff1bfbbfe02504b03041400}
\pessHexLine{000008000000210008d363fced0c0000ff3900002e000000757073747265616d2f504553532f436c6173736963616c436f6d70616374506f737470726f636573732e6c65616edd5b5b8fdc48157ef7afa8155ac94e9cde64d90876d859b1498890f6163288957664599e7675db3dbef454d93ddd21484b4028cb1b08c4e322b412f00b103cc23fe95fc23975b1cbd7ee9ecc288128c974dba7ce39752e5f9d3a}
\pessHexLine{5593e6619950cb5a9667493c2571bacc59419efce8e464f23009388fa741f2385ed3f0933c3f2f97a3744fe9345f51b6e925cad365302dbec859f831eda5f849196445992ac293205d269459d60f4fe97a9973ea113586d36911e79965bd73e72deb3be4615e66050dc934581625c30f9201b98c8b8c724e98d6cafa691473027f8b8812a028838400e722a501879129cd0a9206cb23c1a12ca8a063f13c2ac8}
\pessHexLine{39ddb8203860d3089f5a95b080b1005e311ac0e72c2421080be5484e13d01468500116bae2fd2a48e23050bc8bcbdc9a9549a255a57c42085887035baab508c98ce5a9d4453082b705a10168b264f91905bd72a1d319180214c82927595e10f04999c23c335266d3286073e05404670925f90c46d28a3dcc8d4fac3bef585616a49483ed68cbafca254fc05620720a9a5a56bea419e153f8119207f1fcf32565}
\pessHexLine{4191332e5f184341e338831973d28913f210ccb77998c364958807f9fa6499c405588165347994a7410c9ee6b4f0f3257a1d1cb4fe31f8a138a341c1c9bdfb77f18f65ad02168bc9fd3c2517e4886c7ffdc75f90d3cfe89794e5e4c2b3ac90cec8254567d2f03330a01d9035d03d8e8125d9fee6f738c281074fcb0c3f92a3638b908416a4a02ce5ea85dd263f062f25e86662cfe0fd821c7f08c308d97ef3b7}
\pessHexLine{00bedd02190b979c4e303e5ca27fa46552c4cb04e26672c9e2827adb6ffeee6871790161098cfb4c38019712fb939817937cf63893ba4d20a64a8ae341aa182e9fb8ea75c1d0a3b76f4bd6f22b08b42c081a307d6a9ac51723878c23a6669b56043a474a23c764fbf27730d96ade3889b30d8ce190e524cf920d3935c642dc96a9af341553c2ef382d571bd5ebd7710a7138e8bfae7a82fc987c0fb44a2b9da2}
\pessHexLine{60454934353ca8d84a376ac6ca9df6e1feac43c9712a791ce5e134a5acda911db1b519c570c384c0554c49192da1d9bc8894ddcc27d33ce3cd27599cb8623a2004326a2215c990957a320d58e89759bc124f8acd92ca47b318987398a64f2f7cf8e1210481f5220efcca6c96276123b9b48ef0965d925353896009f8107af00640299b53e293dbc4de27d8476de4c8b85652c0ddbe921d4d5d5013e5e5299d07}
\pessHexLine{1208525cf402f6331dec661c7df9691e920b87d87bc283ced706b8683040e60b91210e59773294bc4d2e5c332d314b8de042f00b2933c3aace08730e75daee3d1319d70d433492d96e21b27aa169ba89446c7bb70934ffa34ab963a1082183e22a49d29f1db072097c8430e5850f01e30942235daa9710b6ae903a81e87a884f9ec1ec9187db2fdc259919f28231442f306de6cf9c11364bc46bc819586e1624}
\pessHexLine{5a88af748d7508f280c5368548f7552a074a39d3fc4a3910ed2b053d52f2389b1321e32336af08c0de0371a0a1f195c3a0019ab7c9775bfe6e057c033bbb516fb8a339e37e2c9310b1079a0918bad54c6d51af7d2154e362c91e3046ac1fc3e748160c4e7795d7e422dd3b4b3da6733cc38f24c6120c86dac0ec160a8dd5fcdfd6e58863043d4d38da7921e1f874224a56467b57945e18706affb726bc030afa}
\pessHexLine{a72da3a06d3a9804896a44305fcb7755508041e8ba208ba6af5bfcaa65dd6db0c2c4e298757e3cc3e5e4dfff903c4e1bb90a71d3cd4720c5cc1b34c568365cc1122a29ee372a0904a5a1990a0d3c6d1563e94654d2b8e019810bc5ff610aefb94a5d2ab71d1d93deb929324639041e523510418d5691a0d63149aba1529354cb987addad36f53caf12a8231056994f46e6ee95cceec6b3d35edcdac1fc316e03}
\pessHexLine{bb0bafdb9f845ecfa40f0fc983e6ac22f4debb03b87dd9130152271d06928eb56340293e0a11eb218b8dc17c1f8617b85b3d3817a44de458036bc732e4db3a4358546787615219ebb6622b82e33620fa1da4571b2f03e2259ee3abbe724efc0842fc9f97674851ec2ef32a5b5c215f0eb188495bcf5f8dadb349556b9fcad0c0949a46143b4813d1f7d0c2ee908392ae15a554ec7f1b0da3890a463f8c6733ca}
\pessHexLine{6806d695b2a4e207e7b8d5a912b11a84b5259ff9008176558cc117df19a81ce53e8836795536745b58e70e990d76282658d42e3f182daed3e36d2c79bfe52566e68b01226d1c30ec7113f59ee88909ac08bb93bc8aedb08b74444e7206b5eda358f41a03b6993c61146bb410b6a4f9e5a3781e43448522a28087de968ad193302882098f9fd17ea4e95f640363f0e9c25331da5968259e78e34bacb689c68c6b}
\pessHexLine{b14c845fef920f3087aedd4c6a41ab9c1956e18872166dfce9881574220ab0384fb0381fc4285b949b95880816b084ce440e24a0a512d95b0468fdfaab8041ade4ba3098fd421fafcf7f1200dec8c0dee9b1d616f2bd3ef8e89618fd69d0ef831b82931565afd5e65df8668823e220421229eb8bcdeae7b22f6e0b2e105b24749c1a6ccec13360e7019467cabc483913c70766e3d938f69924e2c7a0bf1d1424}
\pessHexLine{7354b1930721a1de520f6849d2a0984652b61c3ec15a688d27229198e37392e519559b6dfc881058d74992848307ebe67b1b66d581d0237934232ca85ca3a30c566a470d3d047005b59aa826473b54c59f9c57f55593f62336841dc42963a2c5f06620f6503931108fb6ce9e2616e8606b8378ef81df441fad3dd599d841eb41646f8a1b02f01596da2341aed1bc5579abdabeb5b4d66ab9fbcda74df6d114cf}
\pessHexLine{d3261725651baf9d8a5de5a49d6f7cf9539ebfd6325f808d8829d5f9b7cde41f4c7bbb2fefc760c56983c2abc081ddc50379d4096207816154bb6616d8c6ec2769b0349a8b0d9560d8191019fe6d5b3e6ccc27c139085b079cf23e1bd71696dd6bd360b271dd3054054d8306eb01b3d75cbc5c1f7089a96cbffe5645c5fdbbd8e4c5aae69e839f5ad511e4eafc5df9b259f39c37d66273cfd45a9025f96cc772}
\pessHexLine{ac9b32036bb20ab0aa29df2a2b3b051b2ee3f658a5e0542bbcd40f5dab92d8be52d5a0936c0fa1ceaef2e0ff0f2774d05525f4fbc659980071f1a96a98eb72d8d38febb39a762af3be3cde7ef5cf9e527ffbd5bfcc89ee3c893ebcfcc63fb204ef5fab77b60f21af2057201cb7bffd0bf0c89218b0012244f6759e5196fb092e3760c6be4c755407be6e2d71ec986cfafa86a8813a2072c47374e0833c97087a}
\pessHexLine{eaa942751624bc53a93ec74de51159705da8c633714fe218442dc4f951b37c1551682a853a2d78a3506d95a9759fb13e52922aa8f06b54af441e44e1a134db8747a3643514d36d865e9bd90bdeb25b85baddb9d55d7bd40898fc816c5ffe6a01ffbd84b7ae30d7f6eb3f0b83e95c004428c57a8096ad17b758ac9232330c419e788b01092c60401c696fa87b0c066d9d687836257893a8997331d47d91d77c16}
\pessHexLine{79fd5692687d1d46aa90e13d08e905d7b71e60c5b9a255ea247b05fb7cf0830f6f082490b5b94bd73a148379aad3b22f85e49d92599c3d156568ea74dd558c86f451ed950239f644ed5a85a9794a588d71bbc9e335b14f6898d2d4d75aba82b51fa8ab33786b87817f73a68e41e5cd03c8e405c4e302d716d196d67710a205b1c53582c7609708577b394e0e53a4675818c083e02d15e56a2c1545041ef046bd}
\pessHexLine{a61a89ebaea51aa19b3642d6bc1961d8ca8c086d0e7d35a2935e03fec5a0a9ae5e1e5292ca59190bf378eb85fce74fa4bf1113aecd500445c559d2c668c0acd63d3de1b549b0e921d8d48d62584ec2752b145ffe15f856cf56aa47232f2b88c2c75ebbe016b91088f2494c0ff8545d8b95f979639e6cd5ebc3e84aa10d7f856ef490f9edca99a1b823b469f716c4d22a53106d3078bb4878e178f0bdb0d788b5}
\pessHexLine{5af5fd0a037e5496a304daa3122515e0c8aecb517ba97fa4b69ad591569c2df00e35687ce14ce80580f7ac9a420653906c85f5b42226a06579a1ee3d9d9467e292a062dac430ed22b78daafdcdf36805ff32af276c0ede471e1035151cddfbbec6a3bb2da7868dc45530d3c85e49b71e6a68af1b649b21b24db7d75d9bf0e65add4f82f8cd6b77f3831adec3a83b8b992ca3c737f88a9a03916cbc8d9273453e}
\pessHexLine{8de8f49c86461b1ba5e9825c3253a968ec57058eac5df97383d5583b2a15a1ef127fa4ef0d8f95025aa2145fe1b352600cafc5ae407319ec4a6384fcef74a6f9788b47847b7f14107ea50eb54ca04e5355b120fb76abf948bf1a45b89d4302a3f76c1da4ad57f505a3ed8b5f82bdaeda89b70e989fde1d54825fbcaae03d450f6c4c9a55893e84153b8de6a5c24612bcd68ee64d057dabbb79efaaed4d114cc7}
\pessHexLine{cdfeef20e0ea212ff61bc29b77cd55d771af032757f7e8c651ddb906ac3eb009d95eb89c1d0549abed27f767cd3a09f59217cd073a83d2884b504aeebe50d69ebe164cb1a59650bc828b57a59639f7e5afc8f9c43edbc8fa62e0375664af0e8304dd5e631036e5f73c3a6c8108df3992d73deb2049fc791e247c106023fcc777145b42feee82ab21509621cf8dce24c4d6798ca77950530629f563154cd53ee2}
\pessHexLine{b8c7af9264d0b22bb3f76959a0eceedfe3fb2f504b03041400000008000000210077856ac8540a00006021000027000000757073747265616d2f504553532f436c6173736963616c436f6f7264696e617465732e6c65616eb559cd6edcc811bef3292a081698b1a9b115637390579bd85e2d02d8eb08b26fc22c97227b866d93ec7177539a8963600f41e09c8204c8792f0192bc969e2455d54db239c391e4c4}
\pessHexLine{ab83866cf64ffd7cf5557577a5f2a61451b46a2e4a9981ac564a5b383d79f56af69d5c8bfc2ccde57aeceb3355add2cc9ec96561cfd2faede80ca9accf84518dcec453d5d4b919ebf5caa617b294767326f226b352d5268a7e7b2ed62b65c41cfc0823f853143d38f845f44b38598bacb12287ac4c8d91595a42a694ce659d5a0155bac239be13a96934f6b9c056bd018d621a48b5805c642aa70f1bc065707a}
\pessHexLine{6961a5152d6f6290b5154ba1e15da3ac14b585b4ce232d2ad426177a06af0b0156a799008df3e8dc802de839cd7170aaa52d2a616516a34468232d0d6a4473c0157e136803a1174a576e7d1c6a70b06aacac8599c133a571568bcf06648eabcb8514bc82d480066f50d3cbb46c709e2b5c8997aec853079a5cc5aa4363707259f3479c79d55828d3ab188cc226b4aaeb550bec552b0b1722ca8a542ff13535b0}
\pessHexLine{d082b429d30b51ca7a6966d1c18328aad34a981529eddcdf9afd596775b4b85a891a4c863f393c95cbdfa3a6a955dab80fcf52ad37a89f80e742d7a27c65351a1c3d04bb40018fafa76afd0a1d64a3c8089ba8156100a55fff4ea4da5e88d41a387cc87f5184ee21fc5c0a700b135c00fec89ec11fb63efea639bd99e6827c68f1b16a4a2b57e5061f73798946e731deddf8ecdc28702e7cc70ef512be1199cc}
\pessHexLine{d38b529cbc43c93a3dce9a1a264fe0085e6f56e2de14ae0ac1e3d861d8fc049f1d728ee08534361034cac582c6cf3285edefbb493ec044e333cdfc648a0fd77ffa071c1d839ef13cb352d44b5b50541cc0135830105c5b1019970828a5a1546af518449a1561ac78e8a141566868f4a2449baaab1ad0ea285c8981212b49663d50adb44e8919203048ec4c95252e01ef2b27e087a1fc0b7cfe16d158c1f59fff}
\pessHexLine{de6bc2c6eadba9ed18ed73fdd3bf17f845c2f1d734544e676cbd182664b1995a7c8bc3b67ab038d3e96c51a6d68afafaa7ff4411621fa156b5c225ceae9f22210a033069955b4c9d6b8ee1fae3df40c67e696e43875c6cb0bb415e83733f22eedc19b3b3bdaf122fa46fc4484c4827ff6a9a8a5fe7e30a24a5f8241d26cf5ddfa9d3a5a0b78f3f0e85bffecb3fe13939644755fa52c13d78de29a8af3af5589e}
\pessHexLine{b9573a45caa1b84001304e598b5224f8d3ba6a92e0021217ffd8f6696a7939251716288903f019056a0a4c64711f96ccae4d5dd3029ea5e39e4f01b9fb22cdde7668f45dda10a380692d82cfcc08e7735a18917618e333c1855ad77074046b839fd85aa5b0a049f376c2b5e1761cb646a3e81697e733229839dcbfdf46253d9ecf5af96398b1a0f3012cfda489a386092edbcbcbcee857f51180c85b9b193577}
\pessHexLine{eef08c870189e3291db01eb52c493dbd28f935a3f4b3a61eb2a07606a9aad1b0e79d35197bf496506f4c81c57c5754c6c42d92fa1079840642613d13fd3fe2b2c9c7441e0fae748599261fb63995c2165c720ea9857b3cbbaac43275044c88bd0b6e1ede053734598899fbb7630673d3385c28a2f642c52d3480092bf29950827305ec340210d73c0e8e56b69f1d182ce56707c525d66f94e77bd6755475aa05}
\pessHexLine{265b5895e83a57535295c015e942ab8a394bd65478119b619f982b2d9f64b9ce4a23576961557ac00529f19b422c9422e0325ae6d407d8241f703c9b7822dbb636a7ba0a019568e3723b71bef1232401862c9c731e9e65a9b12f4eb0599a17641578339d4e431a20595a14de268a4b3843f9f32e9b2312d874d434482e8301f19025439a7229b3dfa2ccbc747e00e525c2cdb6f00ea5b79a714cee00c0ce7077}
\pessHexLine{107b178a3eb7936f73b9947b84214cf8c47d938389694e5d86da12d7d5513ccd0338f536ff82bec4f81a100ed110328eab7bf1c1bf77e5ef381bb1e8372161af020e164ef59cb11f62c20bdc43e38b01408268e719e20126e7dbf2ed77f6278ab7e3fafbf065275491e286a3e8bde096753ed815f873115490b39a9ae5bc55d19d8adbb51e77e5fb406f5f929dac698f2478b74dfcac164c6da8eaa5548d41cd}
\pessHexLine{78afb990359562e14654d697421b4765ad5f9ca8a81aef716f14999a27d71fff4a88a5f8eb9ce3d5755292377af84c260121d0e793778dbc847c3a339baa726a0d4217d950ac2dbb8aa2d814eaea8605242d11da88e7eae08b9b79a49c380c0ea221dc59d74bd1f7df85f7312b167460bd072c1ddfc4d16e1aafc3dd29b173c65da264ccf85bbb8409c54745b131ed0c8cc046886ced6038e15bad3a99fb709d}
\pessHexLine{b7018513381d8758a7655f0b5d91c0eb4f4a86b771654b92589eec23c99b0bfa56b49e16d7774a919d4a3460343fb248cea421a3b403f7b2602751ebe2ff4da011f67bf4a9ecd7cbfa3310604b7f23ea8d80c0a21866407ba1c2d3b697b28e27780fdb17503cdaf968ea80c33ddbbade7deea0e3bef1eb0e566ec4c9918f3e92a843843f771805c6aeb9e37ecfb075b6104377423104eddc713e9d6f2e94be4a}
\pessHexLine{759b02b1582d8dea4b5c776e89ef4d4dafc8304b9d5603aabf9de849ed6f28f29faa357274083fd27b8bdac799dd9b67508bf5c60de87732663ccfdf343d26b0538912ba79c3d5989cfae5783dbfd26050c25c37ef482f380a41242fb5dfc778e683e24e841df87454a418f807234a248b3aa9de7a0d69ace0d4fd32b5445c280366c0049268db437ba96180c171a6fff5748b086c788c340cac7d733ceae7d8}
\pessHexLine{9f2fc28cd17bb923b73937ef248e96255ae98c0f68af75b02dda277217e8812376ca79a2a482f6f94dbd50a58f9996e7bc9777c92e0067826648d8324980d87d328507bf6e100b6083a15ba4758b7a5b531efb0949a3baa4ab13da9007c791edd1b1f3cf4a959b5a551243694f8ad15b45c408aa0e1f1224080e8753f81e7e855cf7afb0dab8a9eb10817cf2d2431b97e93e35f429ac7a7062321ae6193ec157}
\pessHexLine{1abe7afc75a873cb86fede257377126044aab3e220384477174a9a98d216f8cfa49518a5453f4572974a3848cdeee4b63bc7d56d818cffec6625b02c44ae9ef0651c935b31dd299827da5dd5516deebab8e3a8b07cdebed49b79fb536f5f438f16d06f02ecf96ded9ed5b05eedd64b06e59fcf54a32224b476c2fdba32967727b8c5d86c55747430ec76200bbac948e10abd44fb1623ff20e0079ee4297eb97f}
\pessHexLine{f8c3e33d577ce44eacf98ce02cd75e16b22d68764bb73a0bbac7c215b80bbb9bd6d9f27517297c7342d75aa38e2ef2ee5cfe90314e1b9e2d4f0fb642bb555b9fd7bec290f8debb81f4c4460e158aa85bbe3b726537ddadd783bbadbbb5ab1e6e9bf68d1b86f54b2e31d5aa29f9028a6e1756ea2a0946755db19db25060b05bd708cb847e147982c685c388185f76498844304d9605f9a758e1e20ffd8ae14857}
\pessHexLine{bfaf94a1bb34693723f989808ca37b9b9204bc172489ded014beaae03330b4015da224fe402c51b5a0fba1a23705c601ce373e93573cbcbd99dc61f60927d1f7f2c314179a6ed1aedb956236a90dfba1fb9c63f5841d26548de0335f0e8972e1b130e93476b9a8364989762672a6d0ae05d5d96c9de02b4e1fb386bb6d312f18c36f127744bf45327d71c4f254a4acc5a43741ffb4350486a47cecdcd3ca8471}
\pessHexLine{bab3da348a3095df7025fe5f504b030414000000080000002100601bd388fd040000d31200002a000000757073747265616d2f504553532f436c6173736963616c436f726543616e646964617465732e6c65616ec5584d6fdb4610bdf3574c6f622c338d1bb4801c07458c180850a0469cf62208c28a5c4aeb904b62b9b22924b915057a2dd0732e3eb47f4bbfa433bbfc584ab42c432eaa832d2e676667dfbe}
\pessHexLine{3733769a45cb847b5ebe9c25220491e699d270f9f6ea2a384f5851889025ef7998dd70b5ea337a27359f73759e297e152eb80df6e398977956f009541e050fb5c8a4e73d3ffe06de963c5c6a1e41cc5291ac8e3ff215f01b962c19d9009311e805875848a139841819349b43113219c0f173cf932ce545ce42be912725718eee22629a179e97e55ca21bfe8ae08d98ff9c73c574a60afbe29c29b52217a01f17}
\pessHexLine{26975fa4883395821332539190140fb6f1f06e98126c9670f894c208d6bffdf5c5f3221e031d691001c3c50b212185f5ef7fd26b1f0639ae5d264c42840f74ae117cc09fb98f5fdec97ca92137c7258ff74b895e77303a83d9ca0308598179e4702bf4021f3f43bc4c12387b0dbc64a1c62709253dde72315f10c2035abaa6a501c3df94e29def431920dc2640912742838019dae0027dec269442b50d7d3e83}
\pessHexLine{c08b56921db29d0d1412eec6aa5aa24f37a2f30220e11a92ec96407878a317ce56ad7b41ce054f908599bacf394218ae6116141df7f5d7bf71738abae4700422c64d4e889fc8ac6a952705876f871d37a09403ad88a4474768da7c1d078ab368084198a539531cbfb1889e6f15d27db2fefa8fe76178a4644a349ada3d1e4da641d9e513d2cb2438206a5230cbb2d2af0e71b6ad8260c3745f1ad6b754a53e85}
\pessHexLine{e9c154eb0db9834e059628c864b282311e62b8e13f6cb8609f278ea78a932efe6156e8ff127e137ffdc71d7c7702cf609022c95ef80f431d2e989c232f1a4920264eb0e929a85b1837e7a6179353c8523e6707dcc661bbeeb8b005bbe1b0485c9157c8efab741ba1a3f49d11fae4be491bacbfe67043f849143a48b89cebc594e5d83ea2ee5a98c9a2bb22453201a6e19913df02613a04c2fc815b666df34ad4}
\pessHexLine{6bf87d86df499a974c69410d32b8c216c4297fbf7a65557b8e2968b5348d36201aa64d0f799365b6dc07ee6562698b782822bccf13737db3e0a33fec2b506d693241da1b7463087805d7aeff8e308dc22a18da2a77001895027721d2c8b0863f321220813675b03ecf3d71d0f6579688c871b56a75f4f3eaf475b790d4c7ac8bc9ff77ca46ab2f7bb39658f7a77299c2b8f26d4530b1c48d458214c27d8a43b9}
\pessHexLine{6b7224c9dc8b75759a9ac6833d8c7d43d1f1a422e77882846c986ba01b81224c9af2430382a615c4630b30d78609539f1c00ac1985f39a690127048a56d1c90c0ad5b614c01d19dae7767630aecdac602c9cc961a794dabc9e464d25d6d27daea761db163065d1aaaa2c02fbded66382046fe8f15a6b5ba3909135c3d86d7fc4b24b81497da6d960389c5cd0422c68dda9f06dbac36e191aa26d55cbad8da9ee}
\pessHexLine{935ea49f42d04f037423ecef718c40b46d1bda0f2d834a079056f43d287a6ec7757563e1a872f2b67a6adf064fd15abb6db570e6321ca7303bbc82887aa55343ec98e6ef3bd2522519f8544b367a61cf1845b562df2ba5fdef3768bbf5c8460bb2f842ee72309dd9c943f516acb29e799ac3a9aa0ed95d14c75385f8376f338eda53531152b61e6d36f1bae67cda92c297ee983c325d09a16e4b43cfbf1048f9}
\pessHexLine{06befce11baaa5ee5e45fdf7e46649b4e79f6ea46e58fb98cc1badfdf09891ddaa4c77f5f5c04c6e351677afd195d9e0c9e9e36f0bb75facdbc2a4f846998b783b887ea4ee1b164eba3247c3ddfff7f917504b030414000000080000002100de5412e4be070000d41600002c000000757073747265616d2f504553532f436c6173736963616c436f7265436f6e737472756374696f6e2e6c65616ec558cd6ee4}
\pessHexLine{c611bef3292ac8c133bb23ee4a27c36b1996b5236411471eacec9320134db239d312d94d359b5ac95e03390446720b02043efae243f204b9c76fa227715537d96c72465a2f901f411a91ddd5555fd77f4da5f2b6e45154b76929321055adb481d5f2ec2c3e2e59d3888c956746b79969352b8fb4309b8a1b9145d1a7e7fcb6560dbf80ee6cc33323948ca2677bbf897e0bc7aa9586e7d04a51285d41a634df2b}
\pessHexLine{5825ca3b7c968d65aa74147db9e1a039f297484d5450974c8268f0a5aa5be25168558141ba9cdf0846521650abba2ddd7344842547cabd5af342dc42933124c9b828855cc375ab8ce0d22c20176b61fcfb33cd2b2664cef50298cca38a655aeda5a5caaea0d6a899ccc400af4c0337ac6c394122104a2317c94ae4af8d288485ed2ff4411311fe17c441150d306358b6411aa3ec697bb95c8154868e192d52bc}
\pessHexLine{2368d496a89079cdb5bd5513477bcfa248b28a3735cbf8c428c7a8a8e35eaa553b9e9410ec2b9d234ac31b78d492f07b8e9af75bdcf139332c45e599bb13d56ac1f5b0b0d2aa10250702b062a800926edf4eac71bf72f68ea2869b44d576b762b7bfe3489b7286cadcfff039fd4451ce8b4173f06d051fc1fd9ffefe1dcc7260f87c22f024dc7fff375a9dc36c9313c19fff78b98003b8ffcb4f90c3252d1fe1}
\pessHexLine{f2be5d38c22536878f22c09fd7ad84d9ca6a1b970e21bdc365f41272227af7be4487baad53da183c0bf26e7dd91d88ad23c4469d32835b1b76c361b3cc586310c36c692ff0d31c0e1d122f15206f30b4404974fef3e582585dd875fd06ce3d90c472771bfc96a14e5e49e38425aa48a49292af6196de81aaf89acd07045e034b27d311e07e7a97203af4814d8334a70e3f7c0c1fc21358e2febfffd549bafff1}
\pessHexLine{1f71d196a5c5161b4d1ef7f4299ef08fe771d59646d4e5dd02628a38a6393ebd414fe217f73ffed37173d22a7883fe652ff216bee15ac1e127f6ad477c1aa03944ec0eb555d2f96918dc4e270b48d5edca2f5e74bcfa5b9294a6cd3290bbe4d8bb5aed8c98a0859c54b2c1fdf77fdd120af9c50bc8364cae79c0a343fd2210ee7ca4c0846759164237e6582b8c39b9262fcc6166cfcf036a6129e988e337428d}
\pessHexLine{9b4830e134b0b1d7da96d3a30ec802812bebda363dae5c6e434a111064ad21124a9a2fc58dc8b9e7b31a41245a47d99a1dd829120c62cf3a602f29e5369ed70cf35f4620c53c080ffa0922043335325f04587a37582dba3bf40b63311723287865788eceee455a15d04b82950b13d78dd5568126ba44c7c19b25e8edb2b12196f30ce5bab473399f7b5539d6292fa8524dad9074eb23538d027660a139d6856d}
\pessHexLine{0e7619436887197b47dd880b2c2b1e84e3d4d16cf9eb70f927f6930e8607546ab00652fc6fccc102ed972f20c15f8c686be4917e93943c76b73567f61395be1397c76e1c767340a202974a491ad6edd2813581daa69454a01beb3df4641b0d176602d2f8aaa3f4694d14dd8920dd60219660f31df0b2e1103735d6363abff0fef83e79f082365c347bbad5f04891d2bf78fe809c5043a8ee38b73e8e0f4143e2}
\pessHexLine{12ab4fb0c4a6bb468064571a8e6a2d6eb0ee039557ea368e15c6f2505dbfcda7b5f53b5c7085d2ae7ce18af6ccd1fcfc03918cff9123bfedf48771838589bb15af465a6ed07a301398bb63431f57f4a1e70340b402fa49e54126425e521379f36eb827adb46d4ffcca1f99f9bbce6c1acee7438611d86729a8e11a36f535bebb2a55f755ea2d7457e983c86e5f0f452c20015d947ecdddf712327b5f5bbd7a14}
\pessHexLine{cecdadb49ecee9e5d7c87890d5b6d8c09f820cda1f5d74d68cc91831ea77798d4914f37f5c5db9d709731bab5dcb503b743637884bca0df88756dc6857eebddc36c506e83258e9926486964aa9164c52fd70ff74c75a365aa34b250cd5e22e76461962001f4d0fa3d0f02668abb0114d5976f586e93c16cd4b5e2caf31e09a1afde74b4afb144932bb8382514a10f27d0fc6e6ae4604fe78efdebec5ed0af47f}
\pessHexLine{bad19d0d3d34f1c3d39ba3b94f76b3add63c7e88de5b69d2c48d5b3867db6f108b6b720fb1c6768d5417197d67346dca588d497347b4dbcd5616aa0c262978047734f1f64907bdab7fc41e3ab6d73a6a6fbfc0d950e4ce77c60df2b441748df2cca9dbb7fdb6d10dc563ea4df87552f20243a96b429064dc828eb83cd28e867de50e21387c6e06292392c71bc2917cea2a26ad940f9bedae6b5467fb458195cb}
\pessHexLine{d6eb6913362aa1db93cd08f288f32ebb65aa2cd14b420c0bb083fa6b968b5bcf9232622270defef8c527d39c3124c3e1e0620a6e40fd9e6aec21a0bc64ad30f83d23cc0a38bd270293e63efe1d8c256078b81ee5841246cc4b51618c3bcaf9039b07c40a2be8766ac95463fe4799c58a22dafde7cf4921153c85fd397c8d2cffcb09c49d9cceefeeee6e88ef69d091c6a37c4714f54da41d9467a3ef00e693e9}
\pessHexLine{bee7f5e060d70b0ea73b3fdbcd1e1e03e7c1d8e407be4310585c3e0f0507235b2f4a04db5b039b231a7af3e9b0b72df78156da4bb34d3d3c4347d89e0a1fe4dfffdb99d6b7be0dd94ecc5d5a71713504b66d45304b6f5c87efc32d4c2788ddbae7023e178d894b2ed7669360dde1321faf11a0f18a14659f0382d4b64444b6457a3291dac7b02c8564f46d1a79eb95a87705a79075fb7f0dd13fe054f19a37aa}
\pessHexLine{d519ffcc8e70b1c5f4198de6746e2b829d7f10d8ca327a270717c19db91fa31ebe3971196e364962c13586697c8d446b9a1dd090effa26f417504b0304140000000800000021007a23d210d90800003f24000024000000757073747265616d2f504553532f436c6173736963616c436f7265446174612e6c65616ecd5a4b6fe4c611bef357544e21b55caea46c7cd8b58ce8b18b04ebc48b5d07390893418bec}
\pessHexLine{99692dc9a6bb496906b6811c02c339250810f8e8cb1e92dfe17fa25f92aa6e3e9a339c972219d16186d38feaaaafaabeae6e2a93499572cf2baaab54c420b242aa12debe7aff3e3a4f99d62266e9b954fc9ce5894858c9f5c6a1175cc74a14a590f9978ae59a860c4e90555ef2e442c43494a9c5b9d4a5e7fde692cf0ba9f908ea399a9b019ef7ece92fe05ce6b1e22587181502c512317f76cbc5745602538a}
\pessHexLine{2d74089998f3e4a9e9029e5719578ce68780ea83347ab1d42b98505036fae908e0158b6770c3d28a83d020129e9762227802b7a29c4139e32095980a9c0c2c9de27339cb7ea9bda436572aec47b5a44a700c6a98b1e225fed6a5c6cf8cc344c9cc88e1731e57683928599522e7b8f8d3679e97b38ceb82c57c00fa0b5632cf9305cf41c7f895c099987e5190695269dbe14c6874d05de33b1ecb1bae16b0d94f}
\pessHexLine{561242b9a065813ede2a8c8fb87c95c712a54e4ddb6b968974f1c75c4ca4ca3c4ff3726c9145abe7bfe54c95579ca1e1c7cf0fe9cf43942640907f61477d7d0a67f002be5c14fce05bf027f87c0a77dffd13de55399c05f8b31ee89fc24f3fc069d076fa4dc719759c058107f00de432e770f219dcfdf86f7a0ce132529c252144087dc1141fddfdf81f3352932be60b1c8c3fe92fe525cce1c5094cb0393a72}
\pessHexLine{5a176deb71dd8ae2cd7c7f1e99400961611f828115e1c91398471862e8517c5c748f97d12d460fceb6df46370f230381cd1c94c63618b761e5cb55b81041a3b2ef603e0119586de1046484e189c2508401037cdfda1f3496d9dfc7f56f927802570b941a338d8125e1d3979f819aa4839a53d86f57fc0db6dcfdf55f8155754603eebeffcbdcae1d4446c8dddf3ec29b3d8d6c271ec301bc8127f07c4579cae9}
\pessHexLine{5ee468a426b8ec2485a4a591341a8e9b19bbe130339133eb858eed58741d4df49825649e2e86d709e173a1cb28e5f9b49c8d59819998f4db6299eb7e4b2ed211b0120eea2550c92912c50d53825da5183b9985f85b9b81a9bc7d47bc681229c1aed70233d6f884fc00be68daf0b9acbd03fe75d7fac2380f9bd13ccf248498c0357c0a82a82d87047ff054238552f349d35cdac6a3d0e8d9a64a3f637a4f75d7}
\pessHexLine{40823846d419724f536cf0b89824a42f5c7769d274363de45413f384266e0e69a2697536b0fe2cb1e17c1dc291094684069b0b6c7d9b325c8bf462534a10fc2c1a7d8c6b7c12e64f0cc93a340db412ca2d0027065122329e6b6a6f57fde9873a10ee27e1e34a9a175da64caa34edd3261a8fa36399a6b8455b32b9365c826181d63a9cd8bab10ba0207024b10d927c46b81bed364afcd84ae4738652686aa21b}
\pessHexLine{3a63ba656a6c6ca998d5cfedf650a4a2445f5f75965a20c8553514f4f70d082c5e141503edc035b02c07987f1595c84957916e157e1c18768062391359d2092578d643654188a952303aee870119ffe8b693d4ba3644c99a93602cd11cd19dd8c0a8754d8a0da287e914e95cc6d0c008c721b48d0da2f5720dbc8e241884929eeb29bb150796723ada7b40e2f16b3aeb33444d840dab6c6514537687db99c75a}
\pessHexLine{bd9d6d0cdbde3b31ebd9cbb1eaeec4d6eab00d0f8bede865bfb4a9713785c5cf017b5bc1fc8a4a183f43be38eac0b2154672e8244cad9a0ded46b9bda8d80a65bb0add2f251dc087cb9df5a50dd9896af585a02a78e68874959999a5c9456a412727e32a1737a6a5c4d2d3364d04565a3aabd231ff6a8c5f4ba2d786df40a46caad7306e6c09b626642dc8a95391bc007f2d4b96411d0927f0098641d60680fd}
\pessHexLine{53b770e97a6ad4f6d862d611e76afd0756460404d65ad9e83e7b9c35c2d4b7a9bb9b3943f6846ddf32b72b75376e443d45fbcc6ebbb4bb31f4a27d97dde16733d2549b558e87f40f67720e5f7fa88bfaaef0fde01091aadbfcbbefff8e894f34d4d4edfe85988a926424812de0cd5ecdf164cf13c262e80e21b22ba32045db81adfa8956ecb4a6aa680393c252cfe42df406600cfbfeefe96ac6c46444225f7d}
\pessHexLine{55891b5425d28b2c0365761b7b4d6297449094a2ccc0a547bdda6ebba842c982ab72815c14b69ab4f54b4bec2daacd61fb3ed85a22ef1c94d4b658ab376bdae634060946d2fbeaca90169f975e63ec2a1843fadb23f783a9dfee404787b4037db03bd09ff1486de2c6ef2ebacccae342a68b5c66023d98d8241a53121d06366a023c059b30e6798989fa407ba8d57cc9aadd6a14372b7e97175559f70ea64587}
\pessHexLine{cd8ec2552da3bd60b4729ac924b837af9f2b36c59cb94d8ef5e2988a4577cc7205d9af1c0dee0f5b38fecfe85b0136227a68a895c2739b544eb793dce4544b9f6b4862370d5b266913d4a17ba372d873e7b876d112a18c963df09025e4a33aa025805f1f3a25a82500b70cad7a09d26ca23b678915522e678795d3d3c9df3f0b83369fea925964dd42e3eef6c39ddc0e9e516db6fb0dca93da672b057b5ba938}
\pessHexLine{3507d56085bc1da77c6cbf26252d783c18660f5554e429f235bdb6b04c2c88f51ef0faca72292dde675487521916d5ee217f35f202cb7dc60439799dd394f6de021f5777706bc6e31c896b88068fc4e63dc869f322e873761b35806e89992142b153c30699d0a5eb70dd4aa315101ee37c3a88c17a7238e89dbb56f6569739964f9a9806832101fef22a413d6e9525ba936c4ce9bb2725a25777d0de96b877df}
\pessHexLine{fd639d63c636f9b6aebbd6b3fd1ca63ca0f2379eb17cca9df3e200568e6bc63445e637e6a46b2e4366faa5517d168f5c3aa8637036b2bcf0812ffe84ade71b62697dd0f8737ceea34627287a61d3be342026504ba70df7ed72841a18ab2cefcfa9dc540d09286360d085bea3ee6612d84b691bfb2e148e42417454e77fef3de8b2de5b4cacb58da2faeda8e205b3afaa1f2e8509eec1f7ec915d8e779e1eb435}
\pessHexLine{d8c481ce9bbf4ef7c72162179cbe26475d8d78813b71974ddbecdde2beee36c3bf2fd107a4dd00d93bc6849bbd339655894b85bd4d2e5c0df9d1b02b1e633b58ef896323c6ffe4b9c3d5e6e3e0ffd841c7037bd21697dc7035e32c599f31ee9d6d5da36fa281788f8cb371c48602694b88d89711e65ec6a8d753922e185db761d1aa443e1d41a5e93f3eb060c45273ddbfa5fc17504b03041400000008000000}
\pessHexLine{2100a537173d3f080000da21000029000000757073747265616d2f504553532f436c6173736963616c4379636c696350726f6772616d2e6c65616ebd5add8edb4414bef7531cee9cae6b489672d16a11a4a12a52818a22b56215ac89679278e5d85edbd9662995b84008b80309718f7813de649f84337ff6d81e3bc9b2506937f17866cedf777eb79b946e63e638d976114721449b2ccd4b78fec98b17fee398}
\pessHexLine{14451492f88b9c4609c9af9fe7e92a271bebdeeb1097be6445bacd43f632a2e5ba709c8fced92e4b0b360775a4606119a589e3bc7bff1d789c6e93925108d3a428f3ad7803e912ca3583382a594e62d870f6480e345a45650124c1ed82146484523c9c499e7cb8ffaee32464c38a8c84ac2580e44eb3efa4194ba008f183c2345a7d9121a932cd0bf942b01525ab69547e4c69544657ac5a9b4936f4e3274998}
\pessHexLine{a26a56d58224848f39436a1465d25b1ca76065906642c80dd93d65242f178ce06da7ef897fad0d5fb270c6b2720deff377ce15c923b28819bcb9848770f3c3ef6fe1fc73f635cb53b89c3b0e654bc81912648245dcf22c2a4a70a7691ac3df7fe081bf4670f3e36f6af979cc95743992af7e7700be83f3399c7d08eef9dc83f148acece0e143d8157c396625e4f0f0ac4164573c02d7ddf9630ff0f704897efd}
\pessHexLine{594af1da113f98f3f51c974fe074e4386855d4cac6bc20b822f196e1d9c2ca2fde826c00b8264df79273819cef8a913f8633fcf437240377b94d90612e818da1113fb5b8c6fba2842aa821d9d751b916a22651cccfe6cb583c7248e26db8235af3f502b10e69125fc3b9c18c2798e6e4037ec0c3cd73bba061ca85eb977340c609ca780af7b89c314b5608881318ff87d24822b5408f20ddb0153121a61c09d9}
\pessHexLine{d6df6a6435f1751cc06807608fdac0d30405f4280240038d0aa049b84d3a7053c71a80536b2d9469028338a39c637a10eeee1a788abf0ef43a6e6545a3d68381c723d4a0a1a8a39d0ef7be0ac2531e1bf1d293db025648db167488dafc48a5b57d922b69988227b4026d758bc762bb311f0dcfa9bd46eb3f553934902c804b4418c7a8ec2eb8da5460e071a132853ef369524a7f20c0f78e0e0b7867154d1555}
\pessHexLine{48fd1a24cd8e4dc4f2203617b0b0a8b9cda9d7a4dd412beef3435294c1661b1b4f59fa5aebbb5a4b979f935281b94e82af5096afae3376ef2dbc59e2f7572204a13edfca4025eb859728c96301f519ee99b122cc2399605fc1725405637bcc42f5202f3cfe645c537dd5905f952f3053fb2df12af3c70e772e6ea94c872a234c497e757cb2732b41d1964c3be84c86a9cf64c1a4aa8f17697cc5725f554ff5de}
\pessHexLine{caf4860d9b177bb6c8e91da005b55330ab1d4b6f9ee6115d319fd6a275bcbcb55579a2bc6e40b6fa82972c5aadb1acec7f2105a39f26d9b66cf2a98b355fa3779aee0cece28f074fb689f015947893058835afeddbf38e59c37e0cba5359cee1b7b5f8fad3f717e8cc333f2734dac105dcc764e917d1b70c6e7efe0ba687e06022b63e780f83f00cd5b06149c1e9dde3c430168fe01b983482f29a608dbb0e0f}
\pessHexLine{83b994660653584fabb30b647d302db887f80f873067bdc9f5b4e213207f0de7076350d4e1cd9ec4c45ed04a24007867a8e24f2018b9f9e957082e50b627516272e549a670158b7691076216e0878cca17781ae323daf362545d77863f420ee17395e2781575a86e743e3d6b28e876ca91021bee7fc7be0a42f97ae75739490ade2d9af74907ecd917c997666215ee672ea4cb27c9bcd224466910f8169633a1}
\pessHexLine{8e1ac21ce27313b178c9b30c26dd6ba02c8c281b41505d41f5564c4bdca2f2635936f4bdce8e899bb2ca586f389f49ccd5c5b3ab2aa6b39c152c2909ef319b7d5bd5a0d59575a395bb45dfd625d6eadf7c04862a4a861bb8ce4d3a6fd10eff4659d9a54f65caea2fa44d8e6c8534bd5d1ddde1645f23d7155846f4e3e5d525341dae8def58b03d3d9d79ac4a287dc51107a4ae6a0651483986688542d28742fa}
\pessHexLine{a80fa5152f94039518dd1ee9edf6ccf3152c65f9d323518fc96ae2e2b4846a738b9e4a59ec275f0c1a9172e5ec31a21955cc754bfbd7e3948358d630be13fd6868630ff14c625bdd2bdb41f9b007f676b5e9b6d0ae998adefc6e74dbee0eabfbff6d2bc89d8d6c579847b00aad0bb7bdda6fb95bdd970cba8cb8553730840ed6766273a39454ad291fb2625a7e2a4a676d69d5c8c0c9099ce3067f3cd769823f}
\pessHexLine{f14f0b042616087c60786ea598239db6ab50d35fabb75a85ba13b20a66eb8a3af77bd620e3ed51aed915b599f24071239037b7e9e4283fed57896c0c260f3ee0bd80c5486d039d56f593d12664fba1a4f8dd8f23792317c9baa5d5fc58b7086f40a99fe758a13d25c55afa239e0954c107c1c82f7961092eafed8aed02df80ef1b0c5ceac20f6b437e4c7e60e1274e2059bec83f72411a39c6d272722c52b856}
\pessHexLine{7890da26cb34a62d71e26889f6b8627101a4e45a46229cb19b5ffeec968e755fd037d9e88b192210f4f68ee6c0c3022339c4c8ea796bd61862b45a8ce1398621426b84d1715af7b0a186eeb55a503af4b4d5fd2b2ebd7684f21a339b6ecfaf9ca8cf3e877235dcf3199cde6e38d218741c3429f97f9a3a0ba6068628839052d3903166200d903af41d6a06c4baa97f151a4f2b4370af61712c9e8fbebc8a4307}
\pessHexLine{0c803411d9f1474999a77021be53030cb86b5e8f042c7f9b6dcc4116d50084ed086a4f8f35d076316b4c362239d9e041f15b96a73c8eba15ab51cd2a3a93ab6ed9b04db04da22b390b31faecc66cac9e4c72018dc15233143512a17d06ea48a14de7f49a3e399701b63182318dabd5dc31b99adfc8724e9f66785aee1e1f799216dd7103e7c6b52522a433a9153839e521c44a4aa66c3102e97d7f6a497732b3}
\pessHexLine{b99acb913922a9e872b2e3432f4f13a62ec7b5c0b81aaf0bd72459b13d53cc135b2d33687ceded8105057383ace5da43b344b3881a30810699a219d46168487966ae57cebca61edee471c078dcf4f8eb1423244be8e07f73f807504b030414000000080000002100b41aa70dd7070000c426000030000000757073747265616d2f504553532f436c6173736963616c4465736372697074696f6e5472616e7370}
\pessHexLine{6f72742e6c65616ed55adb6e1b4518bedfa7f81117ac5b774b0214891204895b81a868d406711145d678776c4fb42766c6b14d41e20221b845425cf6a617f01cbc499e847f0ebb3bbbdef5214dda802a6acffce7d37c336e9245b3987a5e3e1bc52c0496e4199770fce8f9f3e0282642b090c4cf68985d50be6c25ca66a964e9e4298f584af8f290b36882f23e3fa58b3c13f40c2c93a0a16459ea79f7efbde3}
\pessHexLine{bd0b9a8f46106699e694142427a95092058c338e3b69c829aee71c6d0c254454849ce54a8af0bc9329151448447249b9800425704662f6030a9a52572ee19c2c05cc04aa1b2df5ee7816c77d88b379df23291a8124cb9afc000015c09cb2c914cdbc3f62f21e892226d9058511da1eb9e6124e3db9cc512b11dafa18451b6de1aa9f6196332afa906612395132c7b8a103b908bc7bf73d2f250915390969230d}
\pessHexLine{83cabe9342b7e765394da1a4392ad50858c91f1c293f8f324ee16bca531a0fb28430e4c6956313e447699821ffc48ac58dc72461f1f2db94614e12cf13540e336d035abcf892122e4794a0d37b0fde57ff79de05c13c8c620a2f12f8042e7ff9f327cf8be818223661f228cb97f022c28dc7a83881cb5fffd024e02f706da0480eb305443dfcf66c96825f5b3af000622a4d0451c8017e8a632c2cf0c7487c0e}
\pessHexLine{079f817ff9f2ef4570416238efc369c02989fa10cc3993f4ecf2e53f562eeaecf5501a12e31f234f31cd681f1601565c4eb95c227ddf2a0b304b21c505cfc302c2b824954343cdb8ad5b7e158845cfe8840358286ff8386e131f66425e4dbae63c807db8836ca860b4449fa7046b781a3ae1331a6c0c0b2d3bc752e05c20705a1ad057bbda843e7c436490cc6254942467d88a58626882290cec9501566844d1}
\pessHexLine{f8a68f3df059b1869fa5a928a50d1adefb28e6198918c60118c85e59414f50bc221276e34d9591af2c42cb1e7d3f63175677209649a212b35d859591b11576cdf1315455f8f5865b94dd1eac546b65aaa9a56bce649b956fa3b84b33b62d6e7db46c5bde624d50902610691636c2237ab0df55eb02fefd0b0eb32c766a5e1d4cbc3bda429162e9921ce77fd4babf5f55f19e151a69ff7427d5f3248cbe42379e}
\pessHexLine{8ed6dbfd5dd4ec9b0ef3ad9aa2c1c62c3d9967a63895e85ebf30c4b412dcbd5be5157393e331ed66b82a5e2749eb3a8d34d65ee1da54115efef633d6d01e5cfefe0acd3fb7f96355bd39b94516f5d1108bd6545b73cad31e651298aab89c6344a7a2177015a9b283dd1a3351777b78b334aa0e7ddad5d96e70b6ebedd728e3350ed5dafd2e7cd068f9b8567dc652c3eb6f5dce45a34396c64b3875cc70dbfd09}
\pessHexLine{133288693a91d3a1115c5f43e02aea2b298bcf8048b883f2b3844e88990d630dadaae1405ae2da5a5fe0e7b87a1c93541dfabe2413fc7a82ffcf5b635ee85929811c90b5aa263343be4af399b45b658c11d822a2cc61cee414bffea811b49aa274411434af4087de1579cc24c6778424da22c3af0cb51214154364cc53e2c8a94f0f7f1448ccf428c0342d2c8f81eae7154bb356901a89cbea75635cf5f6db8e}
\pessHexLine{b4e1ade5df25acf5ef26992bddbb3e61aab79b2972d2f3e9c3cfeaed5f0b60d1ffff83f869539519ab03634331fb0de4ed6b74a1069b3ee1d00f141fd3405f00b14897a6a77baf55f97ecbe8aad57f97cad6a6f0578676d91a4a4e33bbc3882534152aded794dc668aba125a295642559af636a7299c927442957d05cf433b56af968175f25ac31bd3a1ee113dc479967c679f09f4fcbc06e4a09aa278582964}
\pessHexLine{077a2eeb2e51d7f262bb7c0908989edb18de5ef7e5b99ad31d425c6f8a542d7a4ebdd4bdbd46b4f4fa3edb8a6be4a374a29aa8edb246d545477174de749a21e8c644b72e02cd1b5363d00d5d5852a8ba2978b2b3a7cef39c81289b864b1991365863af24031586f572cac7828c47429337e23b30c712fe6d9e0bf1439e09f354b8b0dc9c8a592c5d65ab8796d160cad4dc780c5771dfb1fbe5ddc6eeae3e1bb4}
\pessHexLine{25f0a6b0cf1b4ca3df5a981db84973c01646989edf6844135f39d78436b3fa2dc0b3df3e3dcf505a0be26aa4ef6690d7adcb5e89da3eb4a8eda332e2dbb7abb9108e5b7ad5847153c31afee8bd66bb1648ca31d9df6918f4cae6362a924a8303c11ade58743268c54a78a99c26db94e3baeb6b7937b5aa86287aa8950c156670640f3429865645472b76aeb3211e24ba74f4ef23ea1140a9b235ea561b12058a}
\pessHexLine{d0d09568a573fbc04cc3f26d76a15eec7ced47367e9c9ab7bda16d0cc3651d54d4a74f73ca89aa13fb16547d374f41d8dce3984849d3faa39071a7189cbb3be51701b1ac6b5ffb0b6da6cf775666df4d56143a277e3d30b539766a19bbcac486c72e26241faab8dbaf6296e8af67f56ac8ec0f82275989277d0356bac64ecb5c3a64f20bfbab5b6d34b5fde6a8ded4279c24a0b5d40fffee3967884d8d15e11b}
\pessHexLine{82dfa583aad3826058f00836acc5eb5195ca55cf8b1a7a1bfefb2d893076d421f16eeeaed46f8bd3a6946f9dcf4e4be8b56647f0399caef2f76b1d7a561fb92bbe3163b76ab87a2761ef9cb928bb70e7a651f64e41750ef9631bdfebc0dac58fe92ad26dd3e1ba104727e85e873d0ae3bae17749b12d00afe7f6a601f81bcbb0df5ab91b61f8263bae0b87d7edeaafb90cf53b277507246f24f46621f92dcb67}
\pessHexLine{09cc1f5860fef19581f9bc7d00d8786e3905063d07aaf3ae1e5f45ec9de7c32e8aaf84e3edcf543455d0706b652590ad5d008ad0374ea16d64f661cd4352fdb02a509d3a1195e106fccfb7e9baadae1b2d378b3926b3c29148bccdbf81fa0f504b0304140000000800000021003aefec2e6e060000a813000027000000757073747265616d2f504553532f436c6173736963616c456e756d65726174696f6e2e}
\pessHexLine{6c65616ebd58cd6edb4610bef329a6e885b468c6f6a5800b178d2d0705ec36419c2206045558912b716392cbee9296d420400f41909e5a14287a2a72c9a17d8ebe899ea433bb2445fd3a758a5e6c933b9c9df9f69b6f669dcaa84cb8e3e4e5301121883497aa8027e75757c159c2b416214bcea4e25d56b04d465fcd864a448de9f99487652164e6385ff6f834979af7a1fa4cf3d0ae3cd8ffc4f914cea7312b}
\pessHexLine{75216e39e89425c97e2ef33261640243c5b230868928620865162a5e7088782823ae34b02c821b3ed38ef3304940647959e04bc561cc33ae58c12318cea088397e5b66f4988a298ff6158bc4b47663bc908d2ef33c113c728a598ea6a1942a12197a8102a3d0946a00f00c2d872cc1b0d046e33bf4c04db25c2fb9a1c89c5cc9b16229b002380b298734674a689955ae6eb8ca78023ae7a16089f8c1a65df9b0}
\pessHexLine{19a28f5bae9da1440c94445033ae7ddc1a04663bc20813505ccb5285b87981f1a63c2b20661a325927b91f4a5da0279e0acd0367ff81e3642ce53a67f8d1f2219f67654ae099139239c7684249809c8af1e39c56a4d276e18c2935235200fd78a2904261719ee18e221b438b3635921ad6b9643c59f634a4812ecf343f15d51f0f93b1544881f4924d1ce7160164c384c3cb6b3886677858afa0f74864746c70}
\pessHexLine{dd875e17b18cc8e2fc7b7a7e3942b36b98bff915e6afdfbf5a7cef7671a1cb75a8446e76bd869107ae858c96c45814a7720addc032865c3c2dd10eadf0741bb7f40e5d7b8e13f11120fa6a06aec2658c0adcf9db9f5ff88d8f179e870bc60b1c9f3800092f20a29d343e439921d76eda9baaca06cfb84c0ab2a902b41f05b72c2939daccdffd694dec1bbf5e47f2e219773a9583c5732f9820a8bc3f7ff797e3}
\pessHexLine{2073f140521bfcc07800376ea098bffd71ea37d04c3dbb079c60949cce9b077a96a6b88081c0eedcad8505a95be7a2b67974ddafa9649fd2f7014173fe7d296e6b8f9e35521ec1329ca16b8d9a04324b66d0335bf85025e12fa0b5e9f557933625e25e50b6af7fc3138e6f36256eace63fbd870bef7e79360e0e0ff6dc6e10092c578deceb1c7adf1d752e3a874d2e3143498ca3255ad828dbdcb056861818b1}
\pessHexLine{bb81405ec3917574908826221f2e852e828467e3221eb01c8b325a7e87f2ab97df6422e993b2eda16799f231b3fcaf74d892dca50fa8601aaea3c253aca14c12ec03ab087996c9661b397a9491794d68fad3b07789b176bb8fa06c7d5455dc4d24cd0724556d090a1acb0dacb36b7e9d9fbf54510d0f1a526ef1dd5fcbefdfb3735b5a8d8dbb8d81de5e25a741c8546484aacdc8a2757e26ae0189e9ca39eef0}
\pessHexLine{5ed95654ae21b940fa7acd1e2166b7565578165b02035013e8cddffcb20dd081e52c74b742becc6de25e1f1d8731cbc698dd36bab6e01c90b9cc6ea92410a3932f40c5fa7313581cf62b96b08a26dfb02248cb043148d33e949a1a665cd802c2368d43829d048ee18a668ca82bccccc4d42c78629639a5fff7efc4065b5b6776c459189e616081f5c59f63ae678641232cca2905e79a1656d7850ff523e583fa}
\pessHexLine{b5a51c16bc6c45f931c5e78edbddb9ea1fb1edae9597769ce862dcaad936540d93d0de0b0ed1720dba0a0d74e16e2dea8dbda4b58fbf1be9018d72feb22aad973d25d8df8ca52df47bb7decd0ad13adb1579d88ee0911589a33da3089fedb9ee72f1794122c74777aa85196b764386f3ad8a398b3e9c9d2416bb54bbd97d48bbd7c596f081fd352aeabcac93e529734b9413a96eda11b603dc5a2f0b45330dda}
\pessHexLine{8c6399c6b856f4608960779067b7c4f94dba3869cbb01117ab2da56624670a5da948d75c39866fcdfb49cc156117d653fae3dc1cdfe626d2d9451ef4829735869795e869bdd90954fbe2ed032f7378172a0b338953648aa685b5b8165702f7b11dd25d237bd75e35523406015e4c705ecc4bc511939dd210909a0b6a4a1ef4fa383399e4db4675a0dea24631be01debe30e4ff55e8d620a926ec32db1c7050c5}
\pessHexLine{78020d12f793416f815253d1d4cb70677f05f50a177f434f588ab1866dbcaa7f842d95d729ca44f451e277092b78b93440df31c6ef52cacb0f80fc791dba31445377ebf0d341ddb9bc434fd705b5ae86f9eb3f16ed096d9404841e0b89b746955d740e8c88558eeaa1c5ea9320c7ed61b33d99458d594e666bfd6ae3315f5a91e6538673622aa341c8a8b5e9584eeea3289d83ce01c55c83fc9f425c4d915922}
\pessHexLine{b042b016560adffea3645d9e7690e28a3eb1843e589092248b5ac8805a085e74b025a951e283fd6d2e3678f3daf12f997f00504b03041400000008000000210010eada6427060000eb2000002a000000757073747265616d2f504553532f436c6173736963616c46616d696c795265636f766572792e6c65616eed594d6f1c4510bdcfaf28c4819d783c8e0302113090d88e40448a159b536459bd33bdbb6df5}
\pessHexLine{4c0fdd3dce2c01890342e18ac439170ef0b7f69750fd311feb59af2789431269adc8deedaeae7a5dfdaafacd241369c9691014e598b304585608a9e1e8f0f838dee7442996107e40552259a199c84f24c9953159bbe0914ca964f93408be7942ab42287a0ade5ed1c4f809829ded0f820fe1b0a249a9690a8990747b4232c6e7204a5d941a3252a8203899519ccc1349358549c9f90e174f771222e51c389b68}
\pessHexLine{600a2682e3207a19cf415292e2881419685c4ab819980719d1088970f6139ab1fc824a45a1a0322b35318062001349c894e544ceb70b29a69264405252e04a8490997da8405b3c656e40a76d621a9f4f999e61644465d169616108c9a6e8989be99c2a1507db3b4190938caa8224f452fe1ed83c3ca689409ff3201005cda199dd170ea5a6aa1dac8d61fda9394f2679fb9870f89eca9cf203911196fb2f0f11}
\pessHexLine{351e1d98f92389ec48f4619e88b41e73d87ec8d944c8ccf93bd664cc38d388d8986340d58e3d10a56498c066009d4e98a19ca2fa4cb8e465a4fa9612a9c7946805bb9fde363f417041f0c8c69cc2b30ceec2e2b7bf7e0982944e40cf0b9a76d3f02cc5f907b8870c16bfff692d612471ec7199c36869220c03c09f5185b3077828fabea8200d6184a77417647c417849610f2af329ac5d742defeea187c58b7f}
\pessHexLine{f09f378f2cf19ec293193dfd026845128deb914248303d5fbcf83742c75ae241e3e7c050081399f5b671e662bfc9cd8c7aa99350c18c86ad29ee0f8ecbb1318c69a571720de24428fd9600dbd07bb8c67e40d072c21d3d4ce1d9d03d5c2690195c3cfff53c823bb0f8e36f48e11c870b1c3de224b7603499e2d713fc5d78bc338c006678f1fcb9f9ab70c6ede2bbdcf4aac20c5ec11624073a4908760fb433fd}
\pessHexLine{01bffe6c7b19ec7de5e9929a25fba2984365675581b5020cc6686221b8f50682f760ac18b62169da8a37829eb751af6663db9752c0448ce2264c0871e30c375b853e826bb4e76d004e35f65855729b73378d1d154dc6b1c273db3527877fef74ec4d446c97683f18cd28f691430bc73b9374c272daaf7f0fc8c7f9fa6c2919d691afadd5481b7e7be678e3b7c01f675d13d8a6c54eb93369ca635d1a5bfbebb9}
\pessHexLine{674ae695d8e657ae6408290abcc43b2de4754fc316f8bb7718169609bafb09dc42585b886160b58f9a02f59bcbccca2cb4bbdc33b0d13fa7e6cec0bb7484b78bc8e8948437d01aae0ffdca2de32ac82b59e2d1383a58242bd910f61dda1e2f8cc4a4a9512b0639194e8e1969866fc397b8f2bca64581c20ce7c6a23a2e0c79706e0b76d106478e445172ab143145cedea84734efa9def8a895952756be644d04}
\pessHexLine{b437cb62fa63c92eb0901b55d42c16fe8309ef97b50c1e3985ecb88df0708bb81d0bdc36872b093e70615b03d72d5873df05979b7e731ffb433bb07bc3103866186179b53e1378481ee2005cf58d615024a2600e85a4d66137ff0ea2ebaae6b75f83cf1f66818bf4d0517f29d2e52056bcb8484d8b4627164fdd1100143e2b81c8b1373e71b6910710d5d82274c2393e214518275abe8d22e331ea808aa0cc53}
\pessHexLine{61b3756afdbb96bc7c3ff76e4a9f0fb345147656c73aeb5ac9fa9c58b50a5b5bded70af5daa9c0f6bedcd4e1dba943b7acdb142f53d66669b64a4c0ce079c3e255777b87d71d00518f7bc3686e777225cbadc65fc5c05a236c08f8fe10b015509ff504d48c5c5098f1cef5e18ff87fbe431c0ed9b9401c8ef6f09655e24de07b0984e1d2e535bc1211aa4d7f040f99d2a8dbf2a99e9d6175d33c3d05a2e116ba}
\pessHexLine{b37aab915bf6bd987fcdb4a9b41badb47df33e1101dc67fa5e9a32cd2e686cabcf68aa513dfbc89fc17dc9d2298d3b2f1f8fdccbca65f274defff558e9bfde6b77ec16d664e5f4ac95dd294d584adde90ea070d7df80d611ae5791185ca44ec0396f75160eecc4809ddde4ae06d565d553612fd116fd7e5d59afd267b5c12081d6add98d48db54ee8d576e73ed2fdd0e83b5a70f78ad026d810dc8e961732bbf}
\pessHexLine{6656df446687673756f32cc35c359268f976ef263cea3f8c452bdba59b3bbdba476c64f4a645bc232da2793ab8f3b17f3af8bc2985f75819b8078af4a3ab70af7ecc79a7c0f34b9aa67e7dfb52c2665d375bf774d228a0cb8f2938b7febfd1ff03504b030414000000080000002100d98c200bbd0400002510000027000000757073747265616d2f504553532f436c6173736963616c46697865644c6f6f6b75}
\pessHexLine{702e6c65616ed557c16e1b3710bdef574cd18b54c9b2e3a31b15058c04051c1845929b216ca8dd919630456e975c5b4a1ba087a268722cd07380c287f60b7aefa7e84b3a4352ab9525c7ae1b17edc23056e4cc9b9937331ceecce4b5c22429ebb19219c859692a075f3f79f16270ac84b53213ead8982a975a38b4bbe49eca39e6cf8c39afcb24f9f20ce7a5b1388228693173d2e824d9dffb24f9148e4dad1d}
\pessHexLine{e63026bc6a01caabc1a57405646656d6bc57614606e11c1736495e160899285d5dd18e136385202d89881c7249924e2d06004f2e90d0184154d21acdca2cd7608e178923245b97a592f43b8b7e445b95a99dd4d807a173400f463b7565e50529392ca3a0054249a4ce710e64c915337414246bad8d5b301378d5a26560515459f16a90eced27891633b4a5c8f01acd1b3c9a1235eccc4062d1a5a664526126e6}
\pessHexLine{5f11b41ba370161e1d1ef09324394e2098846f4fe108963ffcf2063a4cc9113c951a4e61f9e3cff0bcd6b473d5858e13d5149d17bcea26404f471950e481d72589624c7ce5f493d67b7e67f9f60a4ebbb4c2309d76b0cfd1d6caf9cd2181c909140cc44a4338600249fbfd6ff4a70d537eb07cff7b1fce0681405a185c12b338a265524765d1bba4c8c399cc9b108e868cd2f8b30f877dce32f8a71094b7a3d5}
\pessHexLine{063c0ec10ce154b8412e2f52e5528b6a021d5ea07a4dcd24d598bec6ca90b714f07801396632c76e4434339c8ae052f005b5a32a214ce6951c6b3694a18cbdac38c1b4db8e8b2c1322bd883c1f41af173006cecbf67ad1525b63fd462af4dfd66396769baf812faf4e6cc76c0e23fa855035b659b7140a3bdc87479ef9b5bfabf098f316d2e32da4e82947ab71ee38ce586f4c4654a3d474620202a19ec2159f}
\pessHexLine{b102483be00e7c53f5a1b55256668c96f27bdd4fa6cecbb9eb5edfc9b14ebb6818be1b1cdd6bd6f6fcdac3baecb09a714b531fa764894c53df6674b059a9a7a9afe43fff009c538aef59b6a4eefd4ff8e83315ce22176948e4831f0d417c6761b05850ecc6b21a4692b78f4de84cc81d09c32f82a332aa7477e271ca3d79949cda8f1ebf5933ab9e47eb2a430437db29494c516325947ccd4204c7f38820be83}
\pessHexLine{c22bcb828c7bffc68b34139632dc3ed2fc0e914d1d699d4f6408a5ba84b310427f4758a32865699626b78bf769dc71b2a764bafd1e60724601a35538002d0d3997ca890d93b5c06fa0506ee5673551cd2bd9a4e85a7d7a8f52eb8e76c1ddd84da3ad7acc0cf146e578726b4186922ac2f6f2a7ef65bfa9090fc2a577f2ef94edca5e4c63e784bb9e18fcecae25bf3e2c0eff4345eb0ba9a943e2dd071a32eca7}
\pessHexLine{6a51082a8b8f385bef36d8370770f0e49c658bf6fc5df7019cd1da08842381adf6fa47edd332b1a2a70fcfa475037277ea8a54947479cb37d732ba166eae68a9da47c035c4b6e7f1f2b1b21f62971cfb46eb86c4f0d4bd3eb83ea2c7de2dc9d42fdffd1ae1b342e829864624d2bb61c645add0921bd168c597ff50ad374574e3e9b1737aff6f02f657f3f8d1f3f7e7ef1d6edbdb47cf0161b6086acedee0c5bd}
\pessHexLine{ef02ab733206b336d80cf48d2116c56e1be5ad18a267778fe481a7c807026e94da43e094629ec6026d1ff1a1d8d737d3e037c31537c7da3ebe0231a130f903c9df100bae41faf2649d2955f2b4fa3cee6c6721f583270d03308594a8a466f8c0d7e85f504b03041400000008000000210058e49aefc20c0000b63600002e000000757073747265616d2f504553532f436c6173736963616c4b65726e656c436f}
\pessHexLine{6e737472756374696f6e2e6c65616ed51b4d8fdbc6f5ce5f31450fa16c5af12e523448bc451d7b8d16759d4536c002355461448ea45953a4420ed7ab7e003d144102e45014e83997006d81de7bcf4fd95fd2f7e67b86a4b40ed6696218b244be795ff3be67bca98bae6449b2ed1625cf09df6ceb4690b3d3f3f3e99392b62dcf69792e9a2e175d43cbc70d17eb0d133c4f925fbe64d7dbba6533a2d7b62c17bc}
\pessHexLine{ae92e4dd073f497e4a9ed45d255841364881360f5eb1a66225c9ebaa95f8ea26493e5d33b2686895afc9b661051013ac25b42a480befcde20e1e350c20e0470e0f173bc0a29073f85cb126a196b12941a40d037e2b0010bb2d7c362cafaf5803ebcabaed00176f8900b0ba82af95fadaf015af6899f4f9fc9070012c6cb725320822e272c341cbb6b401b6cbdd3479f06e925474c3da2dcd59a4c4df48b44f0c}
\pessHexLine{56a9a87acb2a62219ed47553000ba802fbf013c3f9fedd509868d3ec9e80de88226620cdefa7f58682b4eac773be14bc5a9101be24b2734117bce462f7acee1ace1af7e0aca9971c6da665625e6fa54236f4fa578c3662c128a8eaf8bd87f82749ae605fe8a264e48f1bf201b9f9eb3ffe9c24055b926557969f7415490b42e1c533e06a436e3eff3b824ce0817cf7940a4a00001e9c2484944c900bf8ea34f1}
\pessHexLine{7153b006649882be2b8404a89bafff057fa7482023e9c5f48a961d93b4bf9990fbe42803da15b9263b72f20b925e676437b9f9fadf19b9988a0637edfe7df2724a8b2223d3d7a05e3683b7490206026add18bee70aeb18f7a9110f99d71c9cc8b546241463b103765b7038b0c272475eea45d9887c8a6666d1ccfa5ce5752b6ec994043d21ef937b00759f1c5b86d6f48a91f5eb713d2b2a4ad943dcc387c49e}
\pessHexLine{91e7bc15d392552bb19e83f3b0aa089fa187854f2a5ece0815e41ee0ae376c4595b554f54543b7e3f69272f30cbe0b656813404148ba2ef0e7177fb9ccc811b9f9f21b60fc1280d6029f0bfd841f3439708d0a6353710e1ad04a249c08677065fd1a1fa021a90d475b933cf8f6c6abbcec0af61c800b0427c01ff2027638f64ad9a7c4743b1bb5dada6ba577a13305ee76472b4573ee2c5f4158dbf7841b7003}
\pessHexLine{8b2eeb69ddb880c3371b127b8f1b7c1f527baec551056009ef0fb9574f3ae358dab08675f216dc0b32ef925fdfcabd7aaa3af655856b1f92472881819491f9034de25c876910f011d2e2262edf2329b5bfc69c11bc4ca1f10c09754e89a492814f348c8e388595f1b64ef13d49aa16bb1de889e5bc689ff0684fcdb21c92f776def0c31157bbcfb115094d34c7ca66af855e1e74ec574ea8572814c725c8f01b}
\pessHexLine{26841c396b59c9b034c4b45a915732b853f8d7488a3ab81ccc0ff9d426729b174aa8c5541d7646f9219c525dc0bccc1b6467b343ee67870117303a3ce40177ac49bd34d726641477c1f86a2d0e881a195b10316ddc7d04ccdc7b43bcc612ad5d2964a1769deb4930cff3a25d00e1ac17c6e9cc50c82c87268b59a4b3813ddaefb5776eecb7d286f6cca39feba2f1bd28ab058ea12538e41d839a7a0b39ce7673}
\pessHexLine{634a358ae34e71dc843ef5380a805bd6b6f06e51bbe807251fc0c093b37a0b2daf6c8c8ac150e2abad38b2244ce1c1110455c765746073f0ecaa252934be05cb79c114c3921785e431e050ab1f07fd85798f0f6c0367ebf9825d71c9e65c56f62bba958b81256f69c556d83ef882ba768a3c906f7c81cddb47a031c986de07c4d8bc262fe9a29dd7cb39a245dc72b7d62a82ad69b5625a8e3ddceaee8358c418}
\pessHexLine{96e12d928b81f0d58ba09b19ea9fa75b4f00bdea54a35351602aea1754587d9fe6b445cf4b4f8db8273dcd179e719f66886a6695e0342fb1ab17ec9a8281feba128a98d4525da1a252a345b7e3a7dbbab59b7e1a697ab19b0383ac85b8b4a16509702f74307b240bd35380f9f6bf52cc86b55d2994c1d906d1630792970231790b556233cd0b3fe96c008a6fcb1d946079bdd9d286cdf0855e2e01312349d28a}
\pessHexLine{bd0d790d5b20a9fd89fc813535d8bbfc65a45cd2b2c5f6fddbff1c7434ad02a9f4971a3a0b81661ab792ec19e29eb2926fc09b1421e9d513cd4fdbe539a9628ec098940aa5e20779d0f06aa76f3eff1b71d6a5936f31b330dae81d4abd5316c0798fb2cb65dd5592d09237ad78d2d460d6d54a6d5c2ad14c3c68154a70498056c9c265528830393452d83e1d23830716605db025cea0a0382cd1340a9977947c}
\pessHexLine{6a8b502d6b3efb50ef43807fae57074c04e6ef0841b99faf83ed7014ef99307a889e4402a6382ace99ae5c1c6ec02a7fccc105b9e057f814c338ef73f73bcd9e8a0dc862eae1b145b2f72bb42013bd2512176c6e8d48893cdfd4c55c462cc59567a0145423839917874d402d850c674c505b14e8f72ebea8ec20616d8479a8a1c0cd6d0a7907a0982da05c6e4077a53a484a2c99a6a70323e9a44d228a482920}
\pessHexLine{13e054d882bd01ac5db5accb421244a990fe878123192417433dccb0761f40d0b9df0bf2e1369d409d03e9ad64530842bacf390744afe60be9b53abb42e69e4c8fbdf59a5f6f81bf1b7114b09503a63c92a62193d20e86d80f5ab1a152219625b703e9b9cb574e10ee2d1a48ecefcc62197499085586e11a75fa819950ea341a89a37754ae85af58f6c45ba9c823e21e49dfbc181a1730366fbb85b5ab48a5a6}
\pessHexLine{8c07308a9e3d57a7137377be3060193ec79e923d36d2d8c600506a3f00eabb6bdaaea16f3c8a629b8d860756cb12116b43138b8660e0db4499d2fac2a20b0b83817e1d0b63c48dfab2abeeaa6050e9cac07932aa30e321d85f660431488733083ca84c178a86cdbf5245c75d45acd87f51bf674eb567f2640b877f3c00c93ba9ff9cf1f229bf82badfe6a8b3a848406805db89e8951248c88e0fdeebbcf794af}
\pessHexLine{f050cbe073463de969c42b63717ed1e187e5c874b3679996c5b6b7012157efd40b81875060256b719c6167091fcfcb1a3fd71c364e4a112c56316798d954d9f8992d3b7a194e95606b9de0c4b16ad981a22418abe9c8d6d4a2d7bd1845b7324007235c7c129e0bc489b203c472612f4d0e94e243d3e52364dcdb96b7ee6d07fcedccbd40a3b33f94906fe4a49e9b32eba2a172ad2262eb8c3c7664d5b0fb4a56}
\pessHexLine{b3fe36469edc05e4e2dca3c8972c185005c4511a5402ec71f84ace14dd9f1066bec2be5f237476208e9401cbbd198c5b276a0b64857bce04f6906cb3153b577d907498d3896a80701740200f395a67c5ae856d072283f70c3b5a75a9b2e9b5e8bd550ce35cea92f858bd3e84ee6555c91a198317ac2e33493823fbb7390b25b2dd0d92992395598fe936a772bfa3ca3ef5db0f11153663763b5cdb1f46d54be4}
\pessHexLine{10d102f463b57d148439a8699d67b210c85442d741588df25831b7333d1d87951d85e6f8d868053d019416156732045f2a3e709e98abfa3dac1fe2ba63ef3cf2c71e09a54fd877715cf4ef562c00cb6bda1453de3e65cbd3cfa600bc850df914878288afca7744cd2f78f5a60ba77841a675cbed24da0c4cf71f17bccdb1a91e4adbc9ad363b3c2a92631a3b9e4ffb7758a6fb97596f8cc650e1104a87d43b1e}
\pessHexLine{3f0d0c9f2a37788ac74eba3374e2ec93358922603465cc7a83a88cbca0622a95f0b8bbfe1818e67a34e54d10d57605b2aa798e6e61ec6854a6719f3c87ce917d06edf0123cb7cdc2eb33b32448fc66ae16201d9fb10569788066238f8124d1bde3ab801cce7e32d7ce7855bd538c3f561b1a9bf5108e8c4c82d6c2352b9e28b2f73360e9ed88a9b1fbb2a937924ee6374fa819301396c5a7e1b371f2ae05ba23}
\pessHexLine{0664a0e9f50abd76623457f362bcb5704dd040931371eaf51023c5fa7825e957adb1c20656dd567341c2210350e4e6ab2fdebdf9ea4b3b0ab82d667f53ba2c4c6cce2aa28b43b37e716e8eaafc3b32e6a8ea72ef51d5e5a457448d1f59f527516f7c7415a258dfd901d6d8bc6bdd2bb1bec371d6fe0ee3d4ea2b348a6116c351fcc9de217bcf60fa03f7ded0fd64ff187d2c0a7aac1de8f3c7fd55f5fc81c6d2}
\pessHexLine{e179fc646c2a6037e758b7fa375ffcd31d88cb5f73b9a18bc146efe456ad9a5322e0991e4f8ff6a9f56e1a379f64c906880cb47041c3b3afdbf243b917f6a0c613bd98acc7eed762788ea473cb8f3258ea0c26a50b5fdfe2ae87aa2306aaec7d173efeaf45b6640c89feece143d417defc389a90df7b77867ff045b43dce4f83a03b898ef6bdd22e1d3f5c9d78930c5b71a40333dab437dcd54b630c978e6234}
\pessHexLine{574947278c03a8ec99ee09e1d0f23d17497454e4dd8ef06f711b18680ee448daf5080ac803c102fe7657c3ed8ab1d36a03ec1f5907937a73f0e8dd8b4d825359333d3700feebdee45c3bd8a1adf1508c4f79e39bbaf1e1d1a19bbdfbc3b1077c70fb7de2e646e29b5fc2ea7799bdfb2b636d62bb859a66ce97adfc45cb72beaac12907ff6780778bd936201919b8f6a583ea77bafca53a8453f847a6a54b7b19}
\pessHexLine{cce7ae2a79254ff4862231afb6dd8f281eff96f2ea13d6d65d93b38f64fd3495127c849d8fa614866b7d7c0e0c6d24a283188233f57dd0ee6056c5e734ca6f3d615cb3b002d055334912d8e6c3ff73ea7f504b03041400000008000000210055b8d49606090000f92100002a000000757073747265616d2f504553532f436c6173736963616c4b65726e656c5265636f766572792e6c65616eed1a4d6f1bc7f5}
\pessHexLine{bebfe239bd70edf5c6128a1c6c2ba82ad94d50c711220139080235dc1d92232e77d633b3121927400f45d0de8a02458eb9e4d002bdf79efc13fd92be3733bb3bfc1049054eeb4364c8e6ccbcefaf99f7e8a9cceb824751550f0a9181985652193879717a9a1e154c6b91b1e28f5c95bc3853acd474ba11f6259b8a62fe05cfe43557f328fadd399f5552f30bf0589a6746c8328a3e7cfc20fa0d1cb1cad48ae7}
\pessHexLine{30b14c40794cc864ce819539482546a264c5e34c4a95e327c341d6a6aa4d14bd60d918e410cc98c350d60a58666a562072a98daa3323150c50ee6ccc358c9906464799e24823937569781eb51c155215254f01ce909ce6054a8a826585d42821080d5923ec8d3063cbd471a9152ba29ceb4c890a5922854fcb6b3911e50884b14a28ce725a3a1c493444895c35878aab696d98354aa5d01d19caca67a8493187}
\pessHexLine{cb4f51c6115787c508ed60c6d3d48beb7c7299468f3f8ca2924db9ae58c6d73aae7386ac7809ede9516b4fdd6d36c0ddceb1d70be56b4300eef2b7e3c0949a1fa192e00438f5466ad6c772ca44e917afc4d09065dceaa8711c59c3123b356c200a619047eef675b7f7127d2eb8ea364e941c0a8a67cd4d5f5aa161ca669f70a6cc8033a361ffb74fe8270418b06c72c3549e0a7dcc872fdea08d7585ce77ea32}
\pessHexLine{c5cb6c0e4356687e5facd4cc2bb4aec38dae99126c5070783b85a770fbe77f7c1361d460f422507ec28482b7391ebc44db4ce1f6dbbf5b10e829dcfba22ea1d75b3889e1a7ef60692b8e23c09fde6c8e38c79837e6f77206394176ab187a18854f41a5d7aca8391c107cba47ab04f0d33e7d8ae386ebdd649e1e20b7dbefffd9c35f4f2cdd4b6080a97403e798682375a846803ec9d3a13630e617cf5c648365}
\pessHexLine{88d18ec16fe6b7dfff2bb1720774f6efa0a3319916e9ec8774e204d5320a5301175184e9866138ed2cdc772abf5f7676b4ba2850788a4ac62d1eb139407b2020ab2a2c0bd6147c6670e3c7ff78539cd6032241dbd05b67fc78476867e2982af463386cca5557985d3df4653228a76dc9d530e085bc01f4cbb5c02a2ecc33f20496cfa2c0642d39d2015da32602938395c0d440a0d390381f0e45267869306bab}
\pessHexLine{14b0b8e9b6781cd18d809e636b7c37213f30c3d0072c869b31571cb555e8cda7588bf1aec08349aac7ace2166bdddee6684772d61d7dfe8692f72f7f9ac13cc1a04124fcd4f96ad25468da46a44c6ad32ff85a1c3a83dbbffe001f3d8187a8cf23d87be24ac2b02e0aab6f6f8dbe949aee90c0d6ab8df45d7e0214dce0efd0500ce5a4d091ace6306bcff07e1d2f1dce9b74ec11a2d32d71806e8179664f6caa}
\pessHexLine{c1a347feac5d9ea737785df10bcac2c0704e2a50c322b08cdf1c38a66376cd613c5b90a76f0d350bcee76bce1dbec66709c81293e41c1d6a4d9cc02ba14d5af07264c67dcc205ee68b7b14bc8b3ba5282e8019786889ca291f31e799527ea958b5c1373dd1ece167e30abd2f17e3dc85c155027bd6ef395c519530b46ffc8ee8dceb78350e0681304802c1efe9eb9e28b3a2cef92b4cca3c2003b3785314dc89}
\pessHexLine{368fdfc7f8d8a6e5dd91b34dd15f3aa62ac58762b65b4cad44d27e184984fb049e53b03490f816a12ae8789cd2c2c5d273e2256c7cfe1063f9e9b176d545a0c30a22900cc3c012dd1884f818aa0b1b4fee617f620951c52ae10a0e3e2676572d3b01338a1b98d3df2d0d7c8f1381cd422c955b085e535e0622d3f3d1b3e04b779e1040021d936441e4046e38c52ecffb3ecc9db3fdca534581f11deb30887703}
\pessHexLine{d5d078534b43d79abd502ee23531ef055cbcdfe1f9b38ffd567861e3eeaa36addef7923fd4fb67e9b225519723c027dcae61908d5939c238bc771005976b7f39dd32d79f6ccab6abad357cd265de84324f100a65d5ba8aee51339f9daeb794ea4beb19a7cfc4eb3369f5a1ecbc02b394c7f81c2a33ecd9f220953122509887f7a4eb1f9ece10d626418a5df922886a913228fafd73def6815ba468d3364cf85d}
\pessHexLine{85d931f7036930fc14226db34dc86de66e813bf2d5bda697fb8b3efe79376c77cbad868936bb9a7b31b176f5d45d59459dc2d9982624c1e065280bec02b49d79f8b9ccb5d0821a60379301c3b5d1763e629b0c0b1a5953e94a967660824d3d57ac58693f127077b69bb104a319817819d7b677b0c91e4c1436e57c93d7a2cb6bd1dca86e7be95ec5c65ee3d94076972abedf1106774e64551776a463fb649f63}
\pessHexLine{ab238eb495cee2fb7b8d28db86a2f578c6345a676ae74eb8fc1abee24aa2a38260a0daf0e3bfb74ae348ba7be3dc43278b40174160bfa4c945ca0b31458d4b2f9a9540d759066523435da2b773d8a4a185cb830beb3533a955ecb09e7d8e4288dc71d6d8179abe186a772116457f24518c0077e9004b51dfb0cc5f5f54480c5323fce7f6dbbfc12bcecaf445c106e9192a24b2140f3e63a23cb320014e4ef506}
\pessHexLine{ade37009ecb0aab029d6294d7a1e0490349a7ccda6dcd29f3283914cc81ee5a5d799201e341e733f5fc3e5e51a13b55d1c665e459deee565d3ff6d430d9e461d72f79cdc861e34181d7ad7e16c43efea7487dd5eae0132cd2709c48c95bc79a11416870fea92cf2a3f615d99d6c25b42f9e6034f63c58754043879f10f180070b99ce32deb9ec59c4ed02dafdb8555a175621cfa8edc1dbb47821b7bfc9f2b86}
\pessHexLine{1f8adf511becf5b05cdda4caf182ce8fdd48a0591edaa593a37d3d21c95e3b39fd9c00b19aa6d27fb05cafe21524b63b922f34cc27fc2a1adde2fd60009ec02a4cd55a2684bc805a133f5f91accb1646e3769af3bf769c832731c985cd8cbc55e5a493ffcc0e82db76aea20e0d4f53fea616d770009b4d1c8e1fdd286bd9ef1b22c78fbc7efacea7c9cf24b0eb8078f165d80bf26a85b67d53ced33d3b1d8d16}
\pessHexLine{a7198a5b01432b39aacde0d9f70c0bb38c6d48fb0192fd7a49df6306dc3c7d378f413cbf76f2718fb148f79af5b2f5367f1bb46c503463dc76bec1c5eba8b9098d1737694c9520af82ba8846f2c496a2b479fe26483a6903679334093e0a7269c3d7ddeb6a58c4dd487e3959fdcbf9d794fd6553d649b152299723c7da03559c0593ed7b075ffb7cf5afc365aed1a6f6a9bf21545ca3f36ba4bc6f91d27d9ff1}
\pessHexLine{51f37dc65e1b045dcfbaf10e681bdee01e70a84550d15d080446eded7eb1c44b3786a3aede31f5e66a5998372eda32816066f7ae06cbbe2347accdff19e0bf504b030414000000080000002100d542aa5b63080000162c00002b000000757073747265616d2f504553532f436c6173736963616c4b65726e656c5472616e73706f72742e6c65616edd5add6edcc615bee7539ca037a44dd1491004811d054976}
\pessHexLine{9dda68d30ab1d11a1584c5889cdd1d8be45033a476d5c4402f8aa2c96581a297010a5fb4cfd137d193e4cc0fc9e192fbe76863b9ba90763933e7ccf9ceffa1329e5429f5bca23a4f590c2c2bb828e1e4f1b367d1282552b298a4632a63c18a92f1fcb920b9545b860e3ccd4b3aa3e28b74c6052be799e77d7e4a970597f40cec76496345c6f31e1cbde7fd0a46bcc233095c5091d314929611903c81f83ac643}
\pessHexLine{4705491296cfa0ac994bcffb4def84844a52e0797a0dd32a4d810b48f90262ce059e2625052204b99611c048d3f54835cb685e12cd8f491034e357789bf36b28e714525652415228049db225fee12fcded1fc139de1baf3727f98c4a8f08aa56f9d4b9214c798aec0db50cb90b4652f667fcae6f81d72a18959177f4c0f3729251599098aee06e646c21f77841736896478d641236ea0a46c8f37ac4f19a86e4}
\pessHexLine{986784e5961c3e3e11680571f9388fb906daec1a21a6a5a8acc2242d27dca82623cb279488f29c1214f4838fdf573f9e774550c6f394c2b7193c849bbffef395e725746a953ba6489c828f00e0ea570cc9c0cddffea1f605e0cf1375e4ef7f7919c20770f3fd6b48e065e001fef817b8322625c14744ed54dfff805826ea015ce0a3a5dac166acfc922f71bf65d79a92da870c2e607e114482246c19c0434dfc}
\pessHexLine{9b2a07ff695e54256eba88e49c1414d78e5169b82e622211db0b58a035c3cd8fffd1eb2164ca672a19a2c1c46830e2e6c7ffe26eb3596fd107f0d177c6128f3f03ba2431f250971cf1e21a967a55d92783b2dd800f2c4e895e587a1e5a226a28eba038b9226975d7b0f43b7a76f6c13288cc858fb752a4ca046924afb30c96b7a0884f1f7d06629aae8131e6b27c9750d4f73d860fe11e5ef5f0566af1d1acb2}
\pessHexLine{4001851f9260abf19a738d05b731400798c3d96ddf915b27df5b1b6f2d06b41b7c5cc32b3fbeacd8550d67b06aca06d303478435c8fa1db5fe2c973fa4b75b880eeaed6f82d0dd76e7cde770fb37ca538c5d063059057d92302caea452f701307fb8d5ac5af6c7b7826e635b0f8e8ee0ebb6a0d3a5a242fc814250470f5dbb4a36cb6972b4a06c362f9bd2f3b9aa2beb7d5ea5c8970b0e2c4fe8126bc2acc01a}
\pessHexLine{4a62ddf54893b587b1344524185e0d3f2b3b3b728a5a4149120196912acc4e194d137910c0db50ea2bbabbc3dff0ffdfbf340de4f626045e072a282385949630560add48c06e5438c708326e8fb1205708fa5314e225dab9911c6d606c823e202ea79151029a84f349618c7f16d8d5d033340d044721a1a40a2c23a3aa61469689d5a6e6b296e26b4d11f7fbf6ea268e863503f335086bc9226c39b071b87fbf}
\pessHexLine{d9d03c3835e45d36ad931a4b395cdab0e1cf1a6447b33631d4c6b053420eb7da8b115f27ee4e0ab0821e2af83f1c96d186f68f7568bf8f21be0e403b5bef9c5c51980bc7a0ac0cc6aa8c146337ccdd9e411bde8b37e4bd879d4b9615a6653fc5c71ab5107ecb6419a5349f9573649bcbee939ca5a1e28ffd6824ab4cef2843cdde3e8d89482655ceaef4bef2baa0e6d194e521c8ac4a27f472827fce80940ae1}
\pessHexLine{f9a2115935aee37eeae865b4aeaa1c298c2d84302c0d29b0e34e769150cb63b10f61dc5e156e7ef8b7ca4c7af4b067125434323ccc333a236ebf7e69fb7538fd1dfd13151c2ecf4cd96e671e3aeceb7a00039cbe2bf8e6b71ee0b07ca6cb6b199da42af65c0618abfd2786a8f21af5f17df8149e58af5205537df24b567e9124ac645734d245942ed2eb5533a989eca486262782cf04c9c05ee649d0c94c0d4d}
\pessHexLine{be8c3a64d4033db391f6649d4c62ac6fd4ce498fa515bde10428855b7db7d03441f44e03e43bbaeccad454eabb20d08baf0e0e36c6beab3038e5b859b10ed9168f0b386d8f87b5f168b9cfba71a06f785d1fcf48615dcccc389ff33feaa84913f07589e7485eaf18b187a0d960ee7e8f8a95fad29492c1b00775792ae266f75aaf690e9cd70dab65d0719a55616bd7794b22fb3df0eb2bf77c62837c3d97e849}
\pessHexLine{691ce3ee09e958bc7e3664f0aba77732fbe652cc98cf3a07b0af03e0d73457a3763727bd40209e63eebef70abe9de2e717751ff0caf59b7aaa3c5689dbc9822f60ea003ac624489bd7123656fc5e20603949c1ff5a357f44d829f8339e620358c3e95f2a342e031807c3f3a4713b31eab40254b7c97def56f3f61aa666421f39ef31cc24616cfa72ddc35059a5a5a236153cab29a95bd4755e53738da3824b1d}
\pessHexLine{239b5b184b363d85a1d4ed287047d331d875fdbdd32db860d73efb4b42ee77b43d761cb4ee2286616d9c750352819e365b3ab039a2eda3bd7686e838882b47b8aacf8955cc709454ae3610663aa3ecb7ac131b4f3ec278e256d1350e6e5b311c22f7730ea7455a455293dba0f43591712ffd369e65ee81814d75833b53a883edf120562b6175179a210cef6366d18dbe7cfa557e6603bcbab8e92f169b6c7553}
\pessHexLine{47a38fdf6b3b8bda428df14caca083d6a920dbd1f03603e65c7c03bd10d6e4cd76a17e0b1a99119b50b9cef463bda38222039a3ced038ce96d9d3a7a6ab3b4f7529d87a8b759b37dc332ea64c55b1f77dc6e2cd9d2bd06dbded2dafca887a1b28d2ab5f49ba90fa4d7b5afde0c87f599d4ae6fcfa37d251d6c02f77654e50f98e1f07ba13a710fb2378a345977e73bacbe35762242ff56e1c00bf570a0cee965}
\pessHexLine{dd01151e68b6786735d8196e76937bbcea86169c1d7cd1c9e6fd97f4ee0dfcfddcbccdd33d8368277a2601c6dbad669f34d886e51392243439e0bfc01c7288b2d153f735b3d591ddfab06e272da68f72a636133bb05913bed71a6e436f7d1c6fb7ec1aca5dc51ef01dfcbba85e7fc0f45d7dac4c1f0f940ffa7dddca74b336a7607dde704508d7e6f0b037123edb682d07fb7784ff6763b1a9e79381d45374e3}
\pessHexLine{84c5f7962e5a479c5e92ea17029d543510b7da7ca4baaf4e8b14c2705e2ab65be53e7949f50e9bffd3f427504b0304140000000800000021009129a9ecd70a00003427000024000000757073747265616d2f504553532f436c6173736963616c4f72646572696e672e6c65616ee55a4f8f1c3915bfd7a730e2d29da9ee9d0490d084416ca2442001893211731835bdee2a57b74355b9537665669620714008ae}
\pessHexLine{489cf7b207f804dcf928f9243cbfe772d955d53db3b3b9315232d3f6b3dfbfdffb63bb2b95b7a548927dbb2965c664b5578d61af5f5c5c2c9f975c6b99f1f28dc8d407d1dc26c92faec4cd5e69b1628e5e8bcc485527c9178b1f243f64cf555b1b91b34cd5da342dcc7d104c35b96864bd65d7d2ec9836aa018abd68aad670bb98f1a6e1b73a49deee04ab642dabb65ae80cc898ce384cd7396b44d6363ada8d}
\pessHexLine{c3bcb88171cbb06854c50cac97f5be35c9b590db9dd1b834e37b9e4923855eb297aab9e64d8ee3b2069db40825d1b869c50d70e0a5fc5ae409d7ac00918c60866f4aa153a6152b2d8555a7165a5bd9d03cacd54293eabc360b232bc1ae415c20e0b95ea27a8d306d530ff4979aed1bd82267e27dcb4b6614fbea02d8c9529adb574edf65a7f857cb64f14592d4bc121a3413036775f449a2f6a2060bc2af9c3d}
\pessHexLine{93db57c09283f1354df805cf15ec2c6b5049b311d77ee4a56a1b095afb81d78d2aa4858e1666adf6a849c56f7e297863368283f51fffe4d4fe58702cd83305cecf654380214b13169ea2e34075f98197a2068dc02030241b30666317a099c144aa5832d09da0d5c206af7b2bbeb5ee61b39a9db14f7ff9e79c5def442312c60ae7f233f63bd849356cf652d6ac9eb31a26373cfbc3e1d95214660d30b15bfeed}
\pessHexLine{cf127ee164ea975db9cdafe412445fe17fec9c4958db58004e2eeed6f84d868b935c1423cd96681ff647a7df9fd80cf1089f463600e9cfd80b4bbeb4735ea5ce2246bd6c0174ecec9c30bd8cb5000a107b40321036324e47d38dc4da77b37e88e0f07627759f26c0f0f011e227671b51aa6ba6eaf2d65a8ac95cd406d086218b38b9d943e2912651b558641ebb306e44adc10829280a298a7180880d26cb7db1}
\pessHexLine{6965995b3c974aed097cd98e375b9123a2acc591f055f16268673169cdf9a4e5c7a83b77c05aaae265cd4484b9c1dc52df56556859b4ffe69669c8ca9151a38904ac026154450aac5de4dc4b11d89b393c75fa8bb903dc3913c40c88f87e0f5ea12dc0dc0814d328c4bb15855d4da3368d445b11c0bd63fb903d636f0075b349409fa3614c68d84c95a5557156105629c0d8f9cfd9ecd337ff9229bb5a5e3790}
\pessHexLine{b9579fbef977b7b7d379ee760b7df13db7039ac88233b253238a92ade73eec97a6b139fbe4c4f3a611d8b4f764679b35c45a2b220bcdbcddeaf912a7bda3428664b04944ac27f8644a9bc36c70f69c3d618fc01e1d18c8e11d59da992fb586c11529fbb5d406b242bd35bb7501351302d40d567cbfb6a04f117a38a4db8a86d86f3910b42508555536d3a84a6c39658d173c0b8a0853854b09b0733e28aa588c}
\pessHexLine{2147c02c6c0fa1bfa084698b719a504d5f48587603a2577bde480dd928c52534ccf377ad3615289862f6b133aa35d05f300482cf1c1017c03f0cb5770e3e60d213f618626cb63f98a9a731ef577ae4631c12ab809abd637b42c09d01e2900cea592c93d222654bb4080b06786e3f4f82bd13eb3e11d4f1c3bc762753dd6e6c20987b711e069bf86ef1455674d1f530b751ce749e071f0c83f188a37c4d3c1299}
\pessHexLine{4e428cbccf25a00be3c7a710c76e83413413f54363398ee315562cdb87da10814eb50e158116dc67d84f7ffd4798ffe1cf1ef4d067573acab601f904e2506b400730906c61357c049c107b0e7101cedc08e41a23a1b285c8ebe06d94811e0238815a6c860a62b146b9c8e51d1e2d258da46eda4391e6c638b45619a3f0806d66684398745003576ed4cd851b8c3d89edd3955d905ac9d74eac41a2f56e76fbac}
\pessHexLine{06920dd177b7600e623f8d2ac58ec3b16d9705fe72f566586809b29fc17b3d92305b9000dab9d131ef7d3951f063feb84960d7e9a80862c08d645850c2915a9654f280151c9b96244e6db772231964ac755bdba60946cced5ed010142c70a52d8be2fd1a7ead1837d6a83b0dfbb575a1ca9c82ac13ce86df35bb0ab95378dbc084deb7de0a68134ec07b31b2ef618d3941d96d0bfe5e3b66bb2c0581829a8da1}
\pessHexLine{6f4ff2fa4e1ccd2e076d6038ffadab83e30a0368f938430951b87e0f5cb46033b72f7cb009ef2399dfe3690c222a7e01ce8e97a8791033a8e8fda226d09650efac64892f0fc491b53091a55120ad7cfeee8119f750e80777b36203d6377a569eb0baf6e6b67f8c6a2f30fac84e53c00d59fe346a8a711629a11a77e16c93a8c52628d1095007ee837300e05b9b8b36cbe65df296058c5bc6cb92535f4ac5ee67}
\pessHexLine{300c7bb94adb2db32d60cd86d44c9470061c5393ff19cef8fc3c8443eff25e39ef66a7c6a8379f1571710ea04b2eeef52ffa14ee067f851d27cc786f430fda52975be3c5195af76b01c72d305b5394f8595bfdc1943b3b186428b76b1a6d9f02dd6aacc7a0f73fa2c6400507d21f234881f4e1a2a37d284bdb4d60ec1842a6f49c4ec95d3f736752c66cfa08770f3397280747e83e9663ebc4596bdcbb5f62ed}
\pessHexLine{7165b26bd4712c087bc2849b25de62103885a78130e948baa6e3b20774d1ffe9a926da0f9c3ad6808cb574d98a2c13352334d6df261eec4a04351d511ca5412f849d23a06428e7e1c47a1f3171f5a7bf7fcb9e4cf5bf04beebce4dc48b7c15760f4186b7dc872d99a7ae02b711791da5f8e1c27efd84a18e61db0337802d9c51359ccbdd856664b003e61a9f2b0e75dc876a700e7b2c6d487fb9516000398f4f}
\pessHexLine{7b54545d769daa9d91cc5388bcbfe4e4fad8087002ea81eaa6eca0755304b5588e31e23e831851da0c6b7b44fb9d4b3c5daadaeb0ee85082f7924dc3eb6cc79ab60447e00b8cbd3241fcd94b0d7a67f9803c35cb78b61379b21145f7fa52e3530b10e2d28dbdc40f6f59820b7df7b0037814f81aa28dd8fb2b12ff6a7316d8d3771f01c40e8d1dba19f42d89eb4afcbdd569d88e00ec78d89184d9b54f127e3a}
\pessHexLine{c7681ffa2eceb79e984f10f343c4412170c747583fa0812461b00c165d4d80cee709f6b7f1aed4f978d38e76a41ea8bfc9eb1bb2d6f49749c34d2dfb4022086e20ef6a4c5c4d6c7dc983732e0ffeeeab91ebb8ae269a6d9721567601f2f5cb2dcf71c5ea749dbade9e3e9dba30f436f229d7dfd41c7e698b2ad8d1a686826e706d7b3adde70419be6394463752695498d3a9dc1896cbaea33dacc78af8ee6172}
\pessHexLine{2d0b4da1bcc3c1fffe07538f6d0cc38f91224172716f2af65573a1f03dd11a849c26357bdff2dc8e65602d4c33755b6d4463ef69e95db67fafd14f9934f601c87038f8b25a41ee294b6ddf3e39838c619d0b81d4883de002a4214e0a389574f13a0109fd403cf8d6e0f169d81bfc1e82ee5edea7ccdc3b33ba565f4da3e0ff3c0b519b443c28f2efe104fbe3ae3aec1237e271ed3e03865d38ee0ea837c679e7}
\pessHexLine{28faa94b8068435e8efbbfa011ed3c45d3f9c8fa1dd5840b68093fb0841f5e32ec4f27b52352d52778223e9ee5dd85d074c7bcc6bb261d12026bd7c7d0641e4ef2c1240f272fe3b9eb4066fb4039159ae7bdf0f8f9c4b33ff1bc4eba8d4fd88fd88977650fad137f197ed0128e5d08b7c964fd3d0f9ba997ae93041a1420e3f0ef324579088b78a52656a1f562430c9dd303b7ffca45d796e1776c18df3642f4}
\pessHexLine{6da06ae4169694d35fd889f22cedb3ee9e97eebce0f25788478b70fcd583bbabb1f4dea11807b9b7cd97cd964e23d32fdc58a0e148d24be0db072b493254d13f697d261d07df9d002567c7b59cbb17b387eaea96dfadb09fc6eafc192be86fa0a8bf115ab54d269ea9b686784516cfa4a103f028b75306b0bc6bdce8ce1de81b10ae1c1ca37eeacec69d196771c780f24307034dc80c36dca295c14636531cf8}
\pessHexLine{66d5ff00504b030414000000080000002100e1b78f28d2050000dd1100002b000000757073747265616d2f504553532f436c6173736963616c4f7264696e61727950726f6772616d2e6c65616eb558cd8edb3610beeb29a63739d12a5e2787628b2d5aaf133440db0449800658b8022dd136b7122990d4ee3a3f400f45911edba2e80be41d7a6fdf649fa433a464cbb6d636d27481852472383fdfcc37245da8}
\pessHexLine{acca791094d524172988a254dac2d387cf9fc767393346a42c3f5345c9527b365722e55d928fc435cf9e6a9ea1b4e50faf795a59a164a752a5f9336e54a553fe9dc8ecdc04c117e7fcba54868fa15e6078ead607f78e3e816f50a5162c17af180d829a829d7340872a96831133c93398087bc4b24c5871c9a1d46aa6590153ad0a905581cb310a980a9e672686a37b412059c10d06c537427da23321995e3cf5}
\pessHexLine{2a8240955c8249f191c150cc9e945c33abb4f1132d88945b69b9010a11d767556a1fca54e1f00cc72a69f16528ec97b59b4160b84d54e9822ad8f5339e8e7869e7f0a0dfef6fcc7dc599b613ceac81fb7df71704199f62f4af10453b3f53c64228e1046e7efaa3e71ff0cf9fee71721a0088294838853e412721ec4730e801cf0dc739809c5bd02808dd298f7335631acd209a4e3ed4f125cb2b0e77e138021d}
\pessHexLine{a764fe2edcef0501eac7f00be759e285da7e856b1ecb5e7c8c5ec99846c9fe6481fa278b246506819cd342e7368efefd17ea2c4a386f6b885066dc9a54325f6c4b4470f3f3ef589d55ca1f5b1eed8dd2fb3d76a1b2b24495394f18e6cf2c8ac28da23d7e8d2be15b666353a56982126a9ae498051aca6d424ec445a9eb01351b2486e728c2d1a35eaf430d2196fb35b58ee5aa0d5cd3cd746fc13a809b5fdec3}
\pessHexLine{a77007c53cba98aade7f8478ce905c73435a5ae9f525f1f1e10766d1d847574ed8f9d4aa82cf98e791aa69bfe21273e0be2770bf163830542a4753bff9afd07d3a82a188271aea7c03e76338fd1cc2f3718470bb91099c9cc0c4e0b033eac96699c809c62dbb0c455b72a5bada414b9ce5fac595c23571cee5ccceeba561388950d51d5aef99da232fc86a8c8475cf0156044dd7dc5daac0f7072d1e371e365c}
\pessHexLine{5ee21262cb356d74d0846f0e5d41a1ace77ad308cf162976fab8917d2ced48cc4423bb2c5421a98d521774c357c2c5f80624e28740eb69ee3e53250d228d308bf90ae956d96cfa14edc3d4c71bedf3374283e3da9c54ba205ad90ef4d2f5a2fa00f03ca38ffb44691a59a50b79fd3d0c0e85cc337cd3ccf8ff823175521467ed7042469690e5a48e3c7434cc08d20e0e869a65e27ad5ee6ee5a0dfec8839cd8e}
\pessHexLine{b2be437a3d479e9b24d614db2d279898d306be52e09afa71871e572de6364a53ba8e5132f462c441a78938e826e9a59e1b6c10d061b2cdbe75447cedacc3c7c0c91c48bba6733482cdc9a546604838b5c2f67b4a6b60b5b7b4ca65cda1a8b569447b004f5465cb0a97acb79ff1262ce9ce3ad9898ae7d3fd01f1692bb02d526d6e7de976397991cb760d783106e181e515de56adbdf5a2ebb96ad257707e208c}
\pessHexLine{6de4776438f114f55befe5ce5cee317ca5f40f1f9070ea0bad9e70894f36c113d3eb9798d4178b92df790bafa7f8fed2edc598f4b7be735053b11afb1e84239c1e71936ae18fcf2f614a3da3e3041ed7a7fcade6c1a5d5c2d3d9752e357d8487e66925e1825ae8469b1ac5575ccce6162e7af4e1d374e18e7861ad292e5809742788a704def6b09119965e55d0291a2b721467a2e0d2a0ffad56b00cb26907dd}
\pessHexLine{a1fab25f21325a6f01cd1567a84536e371b65adfc031eae2f2525fddcdd1f58470c1cc56d2ed37789428ca04b311b59b56e4dc39d878749b687da96bd469dec8bdd04c1aba60b6b53d96aeeebbe5849fdc17c6b80b794ffc4ee0c361d379c2f9845edffd7811b52aa2d55fa8f50cbb53e5fbd283fe7a1550971aee684b10debcfb15c8dc81c519e3fd8f0c6dd8f0fd706569d5d60170934feb6d22716bc96472}
\pessHexLine{81c61f09d95614edd6b3ba56e13abce752ddd3fd091fcb7981045108d9fc6239e46f4a61abf12790f4624b69c523d1026688e34c7f560b620a2e7a4b774ff1df79e04a7a895c89ce1fbb5836d0a50b9892741f4be80c3ec0e564c25d1956cdbe68448b2a2751ff98da3554e7e5a144729f04c6ad05b9d61db9ccf6fc7af12f504b030414000000080000002100d1da36643a0d00000b39000024000000757073}
\pessHexLine{747265616d2f504553532f436c6173736963616c5265636f766572792e6c65616ec55b5f8fdcb6117fd7a798a22fbbb16eedbba470e33f416bc74180a6b56107edc36171d04adc5bde69a5b528ed496e0ab44150a4af058a3ee6c540db4fd0f7f69bdc27e90c4951a444eddd9eef9a3cf856d40c399c3fbf190e95759e54290b824db548790c7cbdc98b125ebd78f366f63c8d84e071943ecff322e1595432e1}
\pessHexLine{a3fb152b32967ec59725cf4ebd13e5057b55e04271f9228bf384c8825f1cb37a930b3607cd21585cf23c0b82fb073f097e0acff32a2b5902712b05142cceb7ac68205f42b962c890220b925cf0326342a074c1d72b2618147985b23001ac66715532c8b3b4816859b20222e48b8a7885d39555910958b34854054e5344d9b998014ed104287ecad62c2be54a71bede4471090b942989508278c5e2f310d6bc66}
\pessHexLine{c941c24f7929a55b2f484bb889107886a20a16c44677803f58817b0f21ca129cab5cc1b954dd41aa7407cbbc5857b8df19bc8850422e6013f142ed7015f052a024598c8233880a1c5ab31215571651cce49c5106ec6d15a5bc6ca0cca5e8ace642ce8d2ad95425aca3cd2c38b81f0459b46662439caeb15f6b2d0741be61198818ff24f08c9fbedcb0222af342a8173eef80e7515134646e709c028d2915f82c}
\pessHexLine{afdf6c50ba2010ac3cc937a42a94a8fe122d522e58841b3c3c7a40ff05c11677182d5206bf5fc323b8fcee6f7f0882842d41699975abc28423c1171c679ac264a588f15705db761c2efffc573d7ad6d13e82d75546c3f0e86900c09770064f8093da70f8877f567016c2f14c1abf6021cc0a1625f8e70255cfe6973ffc0b99588aee26399f3a9c1ceec10a3e4211788864e0cc339851ff41db977c9336f8334a}
\pessHexLine{bc2be1dcdbbe543be40b502034c67aa8b4936d94561fa03ab9a7c9d0161c774ddc67d3995ae169dff633cdd491a2fa61d1e08c55b6ccd3c463e191299045d0f3095f0a78f2f8332896e9ae3dc7b928ef74cb7281cbbfbc878757ee69207b86b17f92556b3846af9433cd1d87df4b70e5da93fe28b9799ca7049b3b76321de8f006dee2aacb4c7d6daf90b22eab8cd53e51b540e302ef6dea31792d937e84f4ad}
\pessHexLine{59052688088e357908bf894a0a5f5c77bd9e432508f4b4a6a52c2708643b340e0f47bc4b6da4dbe7fd8303f82d027c42dc84ef65516571241365910bb9aecc47a102a335be421c4df93b45beacd2b4cd9733c03ca03d8c6cf139227f8262269e40f06952895c9132bfca2f3ea755052452d8fffe1d5ef3d355a91e8d3fbe54883f91b4687a48a6da2b5356c2691515c9d73299e18c98b640a51c6241bd1ff7d0}
\pessHexLine{720c34f5b886c5b942f6d502e7acb6b343724083ce3870a4079e48514967725b240f664c5ad771897686965312232a8b7c2dd11979948b87e827505c1817511e3b7f8c09992a096b94275a6934b99c18a545f45679036cb5dcbb4742cdcaf6e1d89b21b29c3cd2653b1ec90a9dddd1d38a4202c35dd8dfb8b7e568edaec7412171093da06a4de767767096ca28542e8efde7df106dd06ba8a03a2d7e599c0259}
\pessHexLine{504aa9c6df548bb2d9b019e28f1c1d98ad1af7089cbc9f891c3d8b1f45c93d24bb073f37fa5c455b06abd8f2760b773c1bf4e9bf9fd0a4300493aaf836592d94a13d4b59765aae4e50d92c4bdc3134897047329ece212a516eca9468a8d328b091eb1556c9375069dd7c087411a51fc896bc102d74784ca1a9f0bc9363cd3e4256935d3098e55c2a4066689804269814a186a79fe909f43bacebd5ab865e4dea}
\pessHexLine{109ae974aa3044cd615043f395d7c106d2ec0720c3f534ecf8adb4a589f8ba31e8a0e1707205484ca59a343158eadacd480bf975e8e47cedcc96aca11f46e763aa143f9a1e0d001c7ea211e0f0610f022ebffdd3c02195cc96f3b6a4dfee24ad77a9ec56c000e7d7504055111edbdb433758876eac20d655a98a083c4fd309b946ebc79cc23443b73fc0236b84a91aab063a4307321620cdf38d6c0580a8301f}
\pessHexLine{70acaf7a33093c0ae3286679aaabdab33d0e47a7cc545605932f60b241fbbd785bf1edec154ea32b73f4ad497db3e29dbcf48cbc1421a2c6e967a259aff108120eca2413db5695acc5da1dd823222b2723b10df875d224c476268346d1b50ad8404d71dca5fac99b325a70ea54bc66d41842ad8a599525f94b499f1087a4262773b269273c85d25e8a1dc8a483e2297cec54f754b769aad029e3e7ad4f5be9cc}
\pessHexLine{29fd555a12fc3463c99b6add16b297dfbd9762a886c37b9ce51b389e6bfb3d40a3e912ee1b84aa478fa016f8cad4a105c9d54d598bb6e8ac31848bb6dc54769f13a01736b6f73b09468f66c6f67487ab76e2921b4eec453bd3d56226aa4e5988b6ca7e24b66c54d13e304a697b64397aa430c6bd21055fc9dcd5018359448739ceada39eafe63e7195e1af92d6322c0aacb0e38364ee173496dcb7056760d736}
\pessHexLine{178cc01d216612f55cf9fd2edc20573395081efed6c20728efa70abc7b70d27a56844f1fd122673213bdf7e08a75eeb220462f9b972a703b934ce49ef3e51799124a79d354153992be7564f5da78b07a271f1df76dd5d37aef7595a430c02837d230233dbb1d2581230ac561e66f49c27efc58de4bbb34b811dab3ce3df22b77fe10f1b5ab0f3b1403997739eabc7f10e860af7590561ced28939b7b4ae7ac32}
\pessHexLine{a3a87585e3327ae5ce6f0642c0607139d995870e659f2bc35215cfb898601d2ae1547a24c6f3f54995f1ad1c918745398465053a076504f6f604ffc8e8469dae08b7e355949d323841e49e7883e35a9b9caa786851ed299ce8a4b58a435c67ee5646cfe8a6215f2e051d3af0588bac32dd42543060e4bcb27fd4d64569f35896348b22cae295be6511c1c58ae3937475790d51167c41572bfa9e21a6cebfa97b}
\pessHexLine{166c894e6ef7e8fd25afd55f9d08d3a03b1fedd113b8a46c290f5754661e80d0a36b9e242953e3e7387ea89065c297f8687af39257f6491e4cc904f8965a3fe770f9fd3ff0df2728906a9ba9d93465dbc1d7fedceab0f3706bc4d797f7fd1a4dcb7dd5b5f8765305aa481d1884b4770602ce3bf453342f95a398f7a6feeaecba9730d7a966c7a49bf6d5720365380a3013efde74bfe4d48bef3abcedb3b6c6eb}
\pessHexLine{c30783a253518ed59c7d35d978eea942637519779318ec8afc3efd3b1c7b96e7e99561aa0107778741f64e8515250c1d903ad00e758cb9575ac334a14592c4e3be1ce8b2f81c635baddf55c76d3f583651d53bab4ad6813c1a953d5deeef877b6b541fe67b366cb75aa34aadd0edc8844b62bc2b8e04e2f63bcf35596f67fb3af9dd6cccee55f8b6d0dd96f5260a613c4aecb8d80f50776f4f6dc90f73d67ddb}
\pessHexLine{f88ea73d73dc8d7bd99a7756bfd28ddccb386f28ecd8cdafa3cd552dc4f12dad88e1f2fb3f9e8770241d02d33b75c838b150ee3ea327e211fa35b794e1b6cc04b5cc76e94277baebd991d5a868f760c850245a1e17351d0ae99d9de13c13f62d7c1761f6c86bdc7edbaf7f85491cd7bdc0dce1c238bd37b2bb9e60e71eb24722ebcabcf01f7df62e309c63afc27799c7dddcdb3f9f5ae728cda3ec1e9853f001}
\pessHexLine{3887d396ca773c7532895512fa7a2f7af3bb0eaffbd71946a5d1b0ce69dffd4eeeb8a3f09d175bdab077c80e9d2a8cea122793984d8d9f686f674f6dfdd45e647ddceb622f3ac33bde67082e6cdb2b9268a4441cd3cc2d77b02922f282b36cb4e1b33f540cef0c8429c727a3c8883f465f5a775c552f7c6a7d3548efb6bd778df54ef6168646d56fe5d76bf210c7624edf2254c681b75dc748de9eadf89266f7}
\pessHexLine{d0de83d8c7a56a4fb582aa46e98667196149390d61d2b4bfad4a13e9db753a8eb2a87a0c8a784223ed4b33b33e3c561d446cbb9fb10d1cfdb361af1cf60349eb33b70324bb3d47bd355e1a59a0deddd21989e4479f7407e5d0f9e0a6e518c28d0b93a1b634f55548cff8778041461fb781415704d2a82adad6f3e1c8457be5839f368014c9d647d238244e24b5245d3879157c07a8a53e617dae6aeaff0370f5}
\pessHexLine{a622b872872c90da908afc56ea3593dcba69a32fd50f75fdd63d1f69be4266d151c6a31ee39164a47e142dd8161372120d5021d21a309044e64991edbeaeb7acd0d5dab7618d9bd4df574188ed327e1469effa27f465b4fa94b8872556114e7c52dd6177eb7f5d3ef9458bf78adf1232b48bfbb087b921b86b85e6d0331f33cfdd23d30e0d9be3c0cf3ed5f0f4690f9e9ca8e9018b0e1d45989a00708bfcdd39}
\pessHexLine{a28daa6ba4131d706ab5e266ab1d5d7f3515a5633e7007d8a998dd6f3f7c47bc629f66aafb69c0191ad8fd3ebdb05a6eeeb792c30698759457b2fabe04de2db152bcde294775175dada0465f156cc96bdd7690148306ac5e7cf855effe6bebe4fcc9a0f7da5af206f7fdca4fd43efca1edcadc8c5deced9fe244dd2fc4db174dbf0aefa53c4b2d13d1689bdc47423e9d9539eeb29fea0c03267a51fb1976a738}
\pessHexLine{e4eabe426bcc6ff77a25e15b2cf2acb2d73b3eff903ca92c759344d95ad14d8e675d723c1bc97e879426b1648307983323d3a45ad50fe41831f76e9f55669aac9a310a6933330f89e29901579bd0faeaea109dde5abb19f234a33c6ef2d6be1e91fb4896c6f9bcc7c9df8ad6cac3a8365211dd89e2f66983243e8ae3cfe3fbf05f95cfd55ca18366c37387bb6ae8e054086fabbca43422ad3b1ff5adb12c7f4d}
\pessHexLine{28f028da3a5b1c1de9e4ddff82aff69e2dccebc67bae7033ba0db6121deccf0d4c8dd60b7c2b47bbfc8dcb5f8ff08f5aea96d32e21d8c8fff0f63f504b03041400000008000000210054a8e9bab70b00006533000030000000757073747265616d2f504553532f436c6173736963616c5374727563747572616c41726974686d657469632e6c65616ec55bdd8edcb615bed753b0e84566bc5a6dd64153d7c816}
\pessHexLine{f53a311ad870165e03be3006038dc4d9e1ac7e261267bd83b8402f0ac3297251b4706f031406dabe419f679ea4e790147f244a9ef1ae915e643d1479787ebef31df248cdcb749dd12058ad67194b08cb5765c5c9d937e7e7d1c32cae6b96c4d977554a2b565cf8269df378c632c6375fb37a15f36411047f7849af57654d2744cdaf69c2595904c1d1e1af825f9387e5bae0342535888e2b12578c2f72ca6162}
\pessHexLine{5ca42429cb2a6545cc294e286a322f2b52f36a9df0751567a4a2e95a88ab83e0aca273764d565589637548527ac5627c18c2a07856677172094f50345f50326755cd49bd4e125ad7f37516b4f6037528a15771b68e51c77955e6625dcd4bd899b062b5e630a78a377544c8f3855c155414b40365712abd8e134e7256b07c9d93750dcb661b25449b918001e25759d55170781404459c537061425bde3fd78b1e}
\pessHexLine{684f0541b9a2056c0d7f5272ca2ebe5bd12a4659f2815efc505b579bc1673429af68b5218f695550bd01253a988fca75c5686506ceaa72ce102735e5d372852e26797cfd471a577c46635e93e3df7c8eff0b822b08683ccb28f92127f7c9f62feffe1404299d9355b95a6722386494c293470c4490ed9bbfe39c310c3c5b17f84f72ffa48928193d61358fcaf9a382a4e320001f4214724bd41423457b048eac}
\pessHexLine{2dd37124a79e9059797d663dc0fd669b80901a704dca22db90976661d8e822770a89d008c7a6a856e84a9b78754c4a80dc4e2a8a9927e40b7207a6357a55affc0ae164a54f468b0bbe101a4da4b775263ca7558e9bc7dded47ac1933ee7f0fdbc29e1985fc9691c0343a53f180048087db9fff3302898c1c926319e2b1f8f37e0c7abf1ec584353f0fc9e84cf95d8ebc0e613d216711af10e90707e46554d138}
\pessHexLine{0d4954af67380826794692325f4166ba83f93ae36c956de09faf2035e864fbf37f4d001c0f189c7cc80f42bf91eb3e5cc50c80068ca73c96b35ffb60e5486d28aa01162c9df469df20e806ca5bd06268093920f7b48e8bf88a92c5ca045cee28c3dd6f004026eaa2305e0105a5ee18d29d3b52b06c42624eeec00e654e2fe2166e7bccf5e094832e35aa9e94594691353a0e1837534b0e96c3d49a5d14343d07}
\pessHexLine{7eb628460892511e4b988bf9910a907cac812b9f899f7edc0d62eebea5a5d050a3eb8188d8107a42a3bec34a35fc96a4a43c11fa9220240fa650532179bc781bc25a57693179fbe37b9875878c246f1d90e3e3710b5a1cd70ec4a74fd23d2388100016f84149117a4ea124e11356f0aa14609574d9cd9e8978269401812c62f5132e8624f61a3d6b071cca170621c32668e45841ebd033627e51f7467628a574}
\pessHexLine{be141994743c0cc89c815343714a21a6f4e388bea23530295ade39f245285bb2ca1c962d951cc92027bf07c347f03b4ae29a3ff946b9159426cbf17860553cb80af24e6ad4249efad54d3563f8befc6eb9ac45ee92ffcee1b97ce2cb44b33aec7159936a703a405121791a7361ef1492d4fa0559282ba2d9b6a90b883ffafd740ee7484e71d9c46bf87ea5a16bb7aa0bf7745d68ec95c7d81ef3c4aa29994a00}
\pessHexLine{42e94250ddfe2963e828117ee814e13913484577070b1929d35a20d165de870eb964b8bc2b45760d5e5b0f4f31ff62ef62dee8f909aa38dc288a042f5008e8dda031e2e634d501c90b41cb2dec4a8cbc504139806319f71eca2c14c95c7bb1d3e9d33a5dc669eac753dbce9d9165592b13b3e331092f6e30e7cc681efbf0d7161576783274854d060cda11a17bd8d3219c03f2650bbbafdc7037f88ddb08ee5a}
\pessHexLine{fa49b18cad84db02739f7f7660c506f1c08823cd8977086f011f52a18b7787322d845bf01f66d08e376e03f28d6307308f537603bd1216f624679b97dd8593214b6f9e0b1d4355321c1f5bd970fcb92f1dfc996950b32beb7b1cf5099206efeb80e3bd92660fdedf2745dc5383480b72200243066ef2a3c1b3c70712cb9f4d3d9546a9d2d3d8e82d3d1d0fef7b04ee86a875c87127f49f773a827c05c74d3a77}
\pessHexLine{893ef1ca1fee49a96be77e27de5e337da9f7bb7d0ad1ae19e7f1cf2d67dcd1e12139c70635ec48491ed797a255cde905adb0490c0f56f02fd3ea0eb11d5dc88637f6d7e157a01ad611218f62968100302a6589681d0b5363252a8b2b94cb17d82d2f3696d8881c1e89f4175df6e715c0e887423581810669cd55784605f2dc58040e43725a96594300236bc2d85081d8db6df3e0dd92c17d52061ad29ecdd52e}
\pessHexLine{1ac5c2cc91bad8c864a6594d957c95f54d0aeab5dde3a14e40c352e3a6a954535487a6fe0b74f31ea0501648c5244d352b9b8bae9aa1b7d7cfbb575fede1296cb08f97a5b316055219babaa63c5a17ec2a9ab38c4358b557dbae1425888ec7d1530059bee21b9d6226dab8c2ea937e9478b0e73322f453a9883e9e7b4c92958268811f197db5c31265dd4c63cd09d8f0909397ee647b8f9ce653b9450454a147}
\pessHexLine{41d6141ec1e51a2482f0bb5a2a061ad6eb77326d887d5ba4f47a9a5180da9c2cf53211e8be100d0b13924cffcde2342d2fec87bc217b91afb20357cd33f54a63fbe66fa09cec87c10aadef4559a6da7f7ec5bb4e551ace364898902d6431330dbfc5ecb39d05ce63040848c46489b0ff820353369f43942a57ec5236cd96a699687b28840921ee1d4a59521048e4c26ddb37ff10af32e9b7dc7142bb238958e8}
\pessHexLine{0de0f6ed5bf2119095ac4a880f89151293f500e5926928e3821464ac177eb2710b2353042eac83690914880b0a89855ddd1e03d0eea568e27a5c873bf63b4a7683b18f48afcd01b8e875966001546569da5cb2c935cdcb748aedb846b46c7d61932ea3d3b8e0acdee439ca16ba7a3858147e20e1c7fbd2b09ab67dfb67169a60e95ef8e35e8ed5531ae970647dec36cc7547db6a5bffd225b35ff1bbfb77faa5}
\pessHexLine{81e24c2a1dc9da49785be7ac4e520ed67a0907ab6d7e93f2d47a9f6011efb0710debca8c411c6cfffaafeebb83a42ac188e2e23995086ef09b7a0b2e1eb14f9bbb923e6c9bc39ac6f76efddd94262ca5281201615a1930a1a7bd6bdd8ccc2b61dfedc8324b5d8c6e6c9cba4fd80e4bc9a94daeae3dcdb9ff2c432bd026efedc992d7774d1212b07e62f53407ec876a293a7d3feb7a4fda86663a868e5bc467ed}
\pessHexLine{fe311e5604883fa5bb5a9f65b8cc679b8aba987a6d3f15f140910e0352a9cb40911c8aa92c98271a51e7544e316405e5a7cb3c5d0086b688b05b7b9d2154b4e158d400aa501a2a7c356708f83bb1eb9ea3e3b450a774e513f70da77b7be8861a02432351f4b6fffc1f086f4828b659c88a09146bb0cf199d90b508c9a21ec04d5337f781ee102a7cc5055f92343fe13f569d9155c6ade2815d62066ff856f5d1}
\pessHexLine{af937bf3fa13b4d8c4976d22623bb42475fb6bb46c37dc5cba1652e52ddbd73759bac4cdc85778be7bfb6fb94e25cd5784027dcb118bc20d610f52b7b66bf7ceb2df3af5c653bb4936b0a87d27ebdae1697a2d8541def7c08decb0af1d37b1e85a3bd2017cdc0bf94e0532764adb7c1c6e3378c7f43685b75a8737d6cbe92d88dd45864aca941af4740f5a9d71da22f8732d4bb2bc0ca4dd24f830d52f05d50f}
\pessHexLine{c2a1e17aafea2dc65fb619bf85dbd09572eb84efe3f16ec0db444ebd4c6e1a939ac61d8ff772b9db93bd2d5cf741c2c7eea27d6be8fdeee73bd2bbe98f245eb633addea5ddd6b16efb7e1ef814ef5228cbbe6657ea6479d67eb3f84e92377e2e710a1e38936f388ec859688ecdea8f7c9960bd684885d89e23b4deb6216267f391a5163c304904a7b99fde1e6d7ffa511efdc591d5235376f18745aa16fd975a}
\pessHexLine{0eba639695804cfc865cbd561aae0d973dfe121f3ec5294b3c4de565eb868c1580c9ebdab1bca289c19366f0520ea664d9a4b0bfdaf5de8cdfe966f25371d830e760a5a2dd357eaabf8b52cf748d7dea69143bee1af85cda71da0cfefd10969fc51567a847740ef7dce612235de3c601dfa3cda24b030377b9992c67faaaa92330ec7ce46d7dd5d827bbfd248fe114f60cbc74ad2f4f7eb7f47ea1dd03a53e0f}
\pessHexLine{5c6accfed6f9845bf24765014d6d697f1e97ff32a8b30fb9ed6fd6dbea91bdd46ab52efcd4e8a5415d1a6bd14d296091ddb04ce22a95151347f86645e5d09ce1bbc77c9d61c5843fb2f9510dc26c8f2eca0a4328bb288a9e61ce2eff6f8dff03504b030414000000080000002100409b6872f60200000608000024000000757073747265616d2f504553532f436c65616e426974456d62656464696e672e6c65}
\pessHexLine{616ead55cd6ed34010beef530ce2128bc4151c0b41b4552b5542a8a8dcaa28dad8e37889bd6b76d76d5cc40df50510e2d82b3c017778933c09b36b3b8ea346a205298976fe7666bef96693abb8cc90b1a29c65220291174a5b383b3e3f0fdf965cda323fca90cb23a1a35258c65e5de0b2500627d044188cac5092b1bdd123780c0710291969b408910b1c699c0b635103e6338c6321e78cbd4b118ab43222e2}
\pessHexLine{1964bc52a5056140c8820e3361cd10ae512bb8527ad1c8364509e4d77a84ecf81275e5cea01267a6f0f7752dee2e5360241281f1f3567f296c05b142035259d0985540ae9cb924a6e01182d2602cb7382a34165c737f1737a6cc0b770cd9688f31c973acdd3d481e9d43618fbbee5441a51e2ae57153792132eafe4e30634c0065a462848f1234ecc3eaf3d74f3058d4a700064b3a9dbb9a409254ad251dac8f}
\pessHexLine{03094f60415fa71b338044ab9c2a323d4b52122c307e4976009180082f09fb17206b64974e0c2d1a4b91b5d17b6266b0efee6ef42109275be754f56e18d401a3a68620608c8294c69c90e7f1b41ef5fd9b1e08924e8474967d9fdc5d07abdbef3ee1106634d51ce77c75fb03060db60b584215c0b8f61524ed8fc991c2f5155cd44ec3356c53e7350461718a1fa619260e0f615edb890b48b2ae134ff0874cce}
\pessHexLine{17eea970424909d4c576ad6d81425ada0301297d32450a431b4abc25f2de5df8a4e9aa295f8b794ad3685109fa7d75fac9d67c9a4dfb8701e9ed01b564bcc7a0aa350effabed6dc3a47ff71b6e431ec75353cea6119711661ea8e1f63a8775ce3566ed13e3b771d162d62270524aff2e85a79d9bdbc765879c84dfdf5a10694ba103a40a9fba9f67db9c20a42025891705557ea6551ce2d292e2d7cf46e7dfb2}
\pessHexLine{69ad5c33c99f5dc7bc69b95bc70994861e30f780cff5819ec360f76e053ef74352d5ccda9d6b374d5cce3e4b679890f0b72cbddee0a9af6dcdd58d87923c53a7ee3d783d2a8b9d74ddd45f07f7e2eeac22be19fa6f4aa99c8dec35c81b37907d08ab9b2f1ae332c2538b93bb5d52b1edc650c6bbfeb3fe00504b0304140000000800000021002405027d36110000bd49000029000000757073747265616d2f50}
\pessHexLine{4553532f436f656666696369656e7450726f6772616d536166652e6c65616edd5c4b8fdcc611becfafe88b218e961a6b577282589613ad652131e4b5b13262c08b31c1217b865c71f89e9d5d590182200892538000468ebef8e0fc82dc937fa25f92aaae7e91d3f3f4da8623637767487675bdbafaabaaa6e745bcc8f860502e26591ab1745e1675cb3efdf0c58bd107059f4ed328e579fb229cf2cfea30e2ae}
\pessHexLine{e7cec3a5f5e8a77531abc3f960f09b0b7e5d160d1f3339a6e1519b16f96050943c674d047f62769ace3e29791db645dd0c067938e74d09f3ac7020c9222392004c2b2fe2c7b3c59cd73089f968ddfcbca8e3e7c512aee633266f6b919853ce41c3dba0289161360faf7fcbc3ba9df0b06dd83bf7c5bfde03e73c7acacb36610f7af7b2346f793d5ae48b86c72f406f4fea59c3a661d6f0b58f7d1682a6a20d0f}
\pessHexLine{d53c8c927092f1ad4fe63ce24d13d6372f78f5ac88166aea4159a75761cb599bf0a2e67396876d5016cb60522cf29879397b97bdf9f3d743f893b3377ffb969db02fe1ea282b6627ec881dc38dc7ec2c6c47591be0b5a0e1d974849e14f329ab7993c60bfe791a8346bc8a85ec5cd37bccbc90dd65e74345ab521f7e3118286e2481a00183b0af964cb2f3871e312fa9e0e37df61eabe04b9ac7fc1abe3f4b73}
\pessHexLine{960f070cfe7957ea3b7bf3977fc0a06fe1b94b331c3f5e311af8985de2a58fe0d225503c971492255ce808442ca05296208f78ca78d39279ce05319224c46831e17014153187e94125931b209384579c2573984e6848f2f9ed703802e33c9934c60e3d0d9235040d4525118a4603cd175990f180fe4c5b985d5c864bc534c85a967c0413b475983760dfae13d02ca4077e0dae16cc8b3888c20646259ae1690a}
\pessHexLine{ab0266c3bf489398c5398114f396780f14e54d6ed8229f1659dcd56608c4968f5831e7b37008e26bba152adeaba412c022de89fafc255bae485cc24da19cca520b6a4c0efb5a0d136398705e9495f80cea7496b482c9984769cc7764d8a51bcfeb2f0c60a00201faec49bd030bc0fed008fe0a05bf6f04af48d8151b547a488a4f08af1aa5cdf316ae37106ac0d471da44c217a47e2f363aa76f1cd9679f94f8}
\pessHexLine{05ff8ef85598f952d496e7b1cf72bef421ca4c5b9f2597f053e1cf72cc160dc658e113140ae27496aa69643c28d953d68f098e05764463e992183318846d5ba79305c4ad8bac88c28ca575cde34594422c1cb37398fb933cbbb196e3ca7e3082c00977203ab28daa30b14870e188442b62fc68d16855a786977dc392a0a5c7bb0353c65b98f58c7fc1eb829cf1cd37df25d528e777de7cf32ff9408dd7770c7d}
\pessHexLine{72482487acb59027ef583447527858a40dee74c0f91008d738c9226b25e519529e7170fa1651c1ae742249853dd52bab6e2cf7242fd0218d340e5627935d81a5c08660332b74acdaaa1f3f689e88e6911edc9b28228b785a33817af00015815bd5829e58d6eccaf0b0dd844154c0828b5a634a29b5910369183ed5f3bbb399748cc9faccd2ae74c9dec24596d466de3be0a2ca7ea3735ec227980436b5c81adf}
\pessHexLine{2336947b81679cf020eff324531a337df171110383239c26a9eced99e27281a6bbc0a7f011dc323f8088aec367a4c59a355d7d6a9fee79082de0643d2b5a37a4d44d4a11cadccb8581bf7cc6bbe146120d4b00ebb19e507e9d896f30d5158cae97ec02a509e8a6cfac2fe381dc5e45c8a91b1f578a8f7ac1c8d38bd112b6902e9c41b9b6144221f2d330ad4f69dc4ee6265c6139cccae3c616f590e08667ac46}
\pessHexLine{2c9a27e00300907a9a0d4727b4614e415848864e115579a5b1e3f314a1057c61fffd275da33de46b98e035bb18b3c7efb3fbe2b3f7d467010c79975d37787557b9ec994b1c7b047f8e58972fbd8757d6febd1373279ab9d0626ed35e76d49d94e6147c7559f56ca243b8fdc078867cd2f8c61acf30db304ce010c8e12f7d7d39a289adf3b2865c3b42f758b31513bddf87d98237425860f012e99af801217721}
\pessHexLine{b26854c3326d13a1d33ccd5095b44e4ac56050e45c7a445400ba8f431c9426f0a860b40610c9c5652484eb0bb5481bba958c3cb628d6f89ba3ff7ae62264168833cd02dc1a8b86c0c5d09a8523dedd67f9397d555c2f99c2f76cb39310a2c6682c83b1f5f45886b695809d001cde6e3b5f78cf681e96012ade671bfd4107fdf9aad3ba4067f5e302ce75ab8190a87b7dee8b412515418098010bf54168c7f567}
\pessHexLine{3ce77598a5af5073f9ca4a80bd03ccd501538fc8d6171b39181fba5a10734ed31ab4b416413980b61e0a3bf38691b67a3cb0e608b3bfe71fd284b4ad420649d01d98b616d614895af94b0f2e6c40afab0b43d878ecc87e69aa4bc45f16470426b6f3fb18e383588b080394c8383a0008374daf31c11c5b130945815db652f656b819229b2a481f22e4b4de625f8d7795827beab5e5a8b75adca246f1748bc84a}
\pessHexLine{3487e097c2425de7a8ef50d9061f96b81933faa036e0191d53e61e0ea2011271ed161f2fb273da2a56fc6e8f30afc5e9efb38a198b69c3e9903e5a60177308dee1dd210c4a139052c0346a9c735b0b869a277dcb6cd6dbfdcbb7772697b3d95bce4607f1c97abe10d967a78b348b476b5034fea39de6491e8fd2bc855c1e0284677d0346e643427b5151d471c3be9a2bbc047b4f2c3793b902772219b3af6968}
\pessHexLine{ed008402098b8db1983ecbd97491b3146335904d7d24948a7449ce9f17f51ce33b8f85d93b7c6850bc0f47387b0f5a03b405783297885e4a1c0346e8b340dbdbadf2a0617487890a237c87115d9ed7cc4897b3b9b950a599f166c668477733e7bddc941af5cc5112771be1ae192256bda8b6527d9807af905b8fb81e014a45480814d9cb61af182e02541fc1f754b603ed972211ef68d6c69e3bc0f1956995f0}
\pessHexLine{874cae31aa590e1ead07651958179b32cc1e371af1e25ada5125b8e080c0cb61bf38b143dc51309744b2e02e8a42b186101820a959fda49e1941c54d90955fb72c35735e3c5be402dc414c9e978118ed8b123d6e779862f8c23947b25212bcc22a38e8752ceb0709a740aacb058973ed18407ddbcba78bbe37236f59ca75a0efcb4ac2ef4a21ec7e14124b6f6f84dd598cb1a3d06b2293dcb15d9169bb5775a1}
\pessHexLine{e465379ac136876d6134f858f71d1b9e01c2c150636a9a5f997c27b5547acd6ee01b3e7ace670d5e22f975d97f8df0660a70792022c5566ebf292f30437d3dcdd87816aae033d87a1d899a49d26ec7334c5e261de35cf5911eeced0d8aed8d7d486aebb117e92c07df03238e9ee195a5e94b5a818396fb9a0ee044005dab2b87d86805ee103659e94dba5b93e726806395c3c5e6f1869ea4e0e8becd88f888ab}
\pessHexLine{24c817f3e196bedace6d35a5e8c3fb6a28802f841c2b60a667b94564e4bdf9ebdf1186e1feb1d297ef6dfe2234b8061cd3262eca6f3d566f1341f523e2767eb424565d100f48cc781d34519885b5021767a656f542dc50a561db7be9ce485260676621e84a35d84b3adb9b3ffdd1ee2afbaaea14b28b2e1d5507ea3afa59afcc3d9df29ae71190c688a9b9aed8c45475f0e3d98a154f449898ac82bb0928ef9b}
\pessHexLine{efa4e8b0aaefb1ca67f77d762c7825be810b197afb08ad3c537df7b30d7d776f951f7384646b17bed72a2bab5d5afdb73a2546c2332465ce6038346c4744d1d44820d8b82cf1780d77f08ba9c97d86dc358b28b2ab1f67e25c47cf4754900463588f568e472bf328215855e7a4213115622d4fe89c3d210df47b59e4b6bf43c84f51b6594cf04883a1a30f71ecb844925845fda4519fb65a2d990ccdeaeaac1a}
\pessHexLine{2b0efd24c9533f64ef923d59630e4a9f64eb6e2b71dcd1ca2c6d83748ab5a1fffc5b1ac81d6902f19fd51aec896655313425ab5150e485dd38c0d0cb111f392231d6585672de404a69d758b630e274829f5f16b0b2951e960674bd2ade78e043441ab3abcaab6893f5754b2bcd10bbf2596f2bb60f7f08ebc7aa62887b21ffa0c89b3604de1c5b2c92ee9ef1882335588f239aa362d1eeb7a7498a6196214931}
\pessHexLine{55a7792de9dad7626a68aba1edc60abe06dc76051766eb946e2904e78a033b633587e8d66ad54aba066a6dc4563e7f367ee4582b9b4ea4888a3e32e928e57778dfbd866f55f0bba99375a466fd349e614615b46d697795ce520a10f459875f592f1583dac10e15116b3a9f9df9c274be7444583891cfc424edf6022d6a0a82399e73c87df6eb807e9216ff529f092805b322cc1a57838bbdf7e87dc12e81ef70}
\pessHexLine{8e617d11735796707a709e70aaa134a215e7ce6662aee6a187b2cdf4c9a96c609eea2866c36e7b361513221d248ed9dbcc7bc8ee6a71867d701a734cc8e9110ddc6ca2fd43a40a1ff60fcd3eec03a9530adfc0cc15afc157240a3a1656d0d8cf4c8590efb483f44e7a482f8cc1edc4682034e8360174210cf34039551db669a1356ac9742c95d2496f51152ec36cc3434e530d64ad7157d7d90c8fba9e8a536e}
\pessHexLine{87477a8c787e1f7804745710c81a3f3d65c9e9b003df74bb87c8393d7d3bb638fd3f45175da3ac47175b63aa26b473c45c4177a57367848dc08aa6eb0e090c066fdfbbc79ea6cd4b16656959e26a2b260dafaf78437cb7cb824de459188551ca22bbc98b790ae179c4eebdad5d03c04893c6ae57194cca7eddab6b3a2c6b1c83b2702fc141d7f649c72bacb17a897a4665f7a1323396732710237eb9b765a50c}
\pessHexLine{6c5dadf029507fed85230832a0811cdfe691c8ebb59d978b93fb93358721c309addf22cff98c79329f14c57e792d18cad8a7628388b1ce691db33acecf87a3e3cee157f63a0488b93bcb1d1e45ee6bf52c20a65bdf8a297c54a15b0827aec0ee329a9735b2726233931233e9fc2763e6c430f3b411afa4b8d4fca52c2b791d0ee93a21c23c8311351e991116165300c971e7803543bd1f4cac36c4522296ce0f}
\pessHexLine{26961a62582a7eb7a37b4f2da17710f43ec06f6be977ab407a208c9bc0e713f1790501d007801d54f391504016e48fdde5f887820ba779eeb2cee5e1fa927dd8af8e5b92f6caf55aa69de644e0b3d67526147f7db9a07b2100eec2a69eb6e955dade605908b823bd68d319e59cb895f32b548ef0aebbe46447e41e77c59f5b56c8da794009dac38f8c7f7e6ff161de4a3d8f13c00e697d4fe76293a4836bb05d}
\pessHexLine{a8836bc9750dd4ae53fc15d35e484a145bda7d14f61a88a98e8775ef98eea573c7bd13ba07963ea85522b71857a744c8acba25ce4e892d10364d8ef1d7c9b89332b9b9a1d899b63ce09580fa8e411786a029270130f8596fe928003b009be1b89d615907fb4c1842b1103d1104222476586e9be64855bf5d6abf47a6abe9badff8d0eef9ac4162f699da1fa85d6bf35c1df09e168d5707647f9a9eadacb0d8a2}
\pessHexLine{ac3bbc766837b772b35f1dc27ef57dd9eff54e6eab2b4c0c7cef9e7035a644e509c33333196f39e843be6bbf04e541bc4711a7b0e5c20260cba4805c572434bc532563a5e46bf0e115af6f58b398cf439017b054885fde562f2e145336495b96f17cd626701333617368330412c0434dd90f2ed31200cd9ac373a7d682dbb304d57b53f458bc27b226833da2058a51d25965c0c889b598fee2142fbda8a86189}
\pessHexLine{01ded0dc922882332ca7d85a226ac8184154e9b1d623eacd046179f499f606edc2c97262e1c85c351467e5d14831208806bc009840470035e0d979ed358369cdab05cfa39b7b6d71cf4ae2c92d7c1817658b18170431c2d4809477535dbadd2b819cff9085a57dde79c06be78eb71ee8d4a979bbd66d907de3b554d5e64ac8ceefcd1e775a2760a3f58356ab30bd7763632c6cac1d2e7001d0e88e99700823e2}
\pessHexLine{c854efb53e7cb2d31601e27b3446f4ae6657fd69b24e6f042989b25ebfe383e445bf07e191e8b30c3afdef6d95c11ddff33deebd29412f765ec207dc00ecddc5f61e775f0533a0ce1b97da40982b11e9b7cc6b6aee6c1f002f36d03153949bd5aeefed1eaf48a1390b850e7ab54cebec7ed79d56dfccd5bccb3773e5f1582cb8c0e3817813762f55853bb8b9f592c45efcadf266da06f4d2ad86f8a6fde6ae55}
\pessHexLine{5bebc55a11eb5f380e5032af5f842f45c1598810eca927d1aa93cbc6d1adeb2f2815f5f66ada35047a0c82b696c7f9e6e9bc0e6b43ed7877e4fae9b7f036096c252844755303afd925a3a1d97c064b0a4ce28b10e633459c1a771838766fdf89d79443fc85a7a313446b87a43a184f37fe7f90fe07504b0304140000000800000021006e3d925dd01200000e52000027000000757073747265616d2f50455353}
\pessHexLine{2f436f656666696369656e745361666554726163652e6c65616ee53cdb8e23d771effc8af3120c5bcba1962d41b0571ac7aba11d1bb0c7c2ae01035a8c1bddec33ec5e34bb7bfa32438e2440300c43790b02c4060c18f68300275f90f7e44fe64b5255e7de170e39bbab44c82e96db9773ead4bdead4297253c46dc62793b28db274c5d24d59540dfbec272f5fce2fda0dafd2d5cbf08affba0a577c68cc8bf0}
\pessHexLine{f69f78b1e10d0cfcac2ad655b8994c7efc8a6fcba2e6974ccea8f9aa498b7c32c9c30daf4b8025669f17fcea2a5da53c6fcc2a93a2e43903c0121e5e4a54ac4bebe56f8a2afe45710b4ff335eb213da979131425aecf36e1f6673cac9a88874dcd3e7c4a7fec01599a37bc9ab7795bf3f82510fabc5ad7ec2acc6a3e3aecd72110b7da33a8e2e12a09a38c3f3832e72b5ed761b57bc9af7f5aac5ab5f4e4fdd3}
\pessHexLine{53f669d1e6313c292a8630e376c56356850821ccd8aac8eb26cc9b7ace4edf9fc4fc8abd5c855958d12c368dd83376fffb7ff3d8740b57e2950757c0c6923d3b9b30b69dc73c2f36691e36b0c2fd3f7fcb7cf65b16b1fb6ffe0eef72642bbe99c3fbe7516d064c264dc28b8a6f5819a662b96053e405fb22622bb1ea57ec0b5cf53378ff159b26f2526016b12d209544383422a82bcf19b06230f78c453bc031}
\pessHexLine{096f384b0061851b0c9ffa8ab4dfe27a67ec226ce665711b643cc0ffaa749d34c0801d8bf92a8db9c7603180c5b7200d76ffd77f4fe68b795385790d90672c99fbbd7b5fdfdffff53f0cbdb561f008c582cf92665b1e2354db43fe17e876a8fcf1ab1af4ff92f5a55be4dc52285798783dc7010a7504c25ee921333d62c6e043227bffbbaf2d4c01e4c225d1bbdc83ce1daf8afdf8d088fd08e19023319a9455}
\pessHexLine{7a13365ca3b469b36013aef3b469610a28c08e067ffb95ad18800103c9a3766c7bb6843a819376dd37a81d62e696bdc7765ef73d90ff84064922ab5bf6eae77923870580d98ca15284717ca97500150671068ae13f063825bb3e5575bb19a7ea4d688a2c9a9e8cd1b4f03a4690e0fdd4a20d48020ac058008250e02912261ee35b419827451f8290b31d7b85dca8dbd56aa6d9d0dc1697acad318824c9101fa2}
\pessHexLine{77cf87d303f860538148f16be241ced73366f105ee1539ae0893ad58ad4e8a5b363ded2f18c13a7215c90ee0de909707a5e9b8bc9d72f3162b7abe7ed7f1ef3bd768852e0b9aa75b140d8d70b400421531d90e5960178321ac6b1b7d3d40ab90a4f66c62be00f2e78b9e135650bbaed8c6fe10a78cd7903fad43cff1cd408871ce026947ffa6aeb3013c7d8129fce70dbef5c55bdf53e0368781f3f7825b784e}
\pessHexLine{4834ca8186f7ee950357e929c7368629535739c85407349d66bacabeb5a4bd2350bb0340ad8640d98af3ff52650fd1b15840b429540e7c556c368accceec9d98bd8d0fd667ff8dd6f269ad1165c74c908fa77f5f0c69fe403a7890eec340ca58c49a5b5bfdb52c3a249af1260b7840790453fb5c948c9f8dbef2475364607099f10decf54cc4eca6c9838c11d1b1b39d111e602a9ece7103b5e6153c239700d1}
\pessHexLine{97afbb6e01b6306fcd2fd438a0135611be0aaad686e980f00accf30ec8f2ad44e0381bb575c162e34cf21459a6af2527f53da515b8dc2aac9b40e7ed9451a20ec08dd42592d2f33c4610989123c3b44380dd473d6439157ef2d8d28869a92876368d03c142e845c73e4a8a0b0a6ce98deca1ca61ee968fe0ae047c82ca25017e8b00cb9ee44b4bad1cd729fda59dd6f238bd4104248880053abd1df6a3e589f7}
\pessHexLine{a6507c82d2f371bf6cb317829f411d5e819fbb65b9252dedf5a8b8a07cd80bbeae59ee098c6ee0e14fd31ca6ddffe15f057fa621bb93433d9d33bfe065c56bf01035bb61a1c9989de77712681276548226dc757ce81d3ebca56db6087225fcfb804472ab5d8b2a1631b05d9762184e3b8b55014cbae928d306efdd7c18904aeef480abb4c2215898fa15589f60dff4169fc1e26a296b05f52850538483bf318e}
\pessHexLine{87afd4a28e4c34d0d24d919c2580876dd608eef5179ff39b306337281a4abaefcc74f0dd55c5415951be2019109dde5401661bd4bf8d50c30de9d1a8fb71b93b639fb66916cfc3b2e4e88f909440dca800651c0a71131960b433ca60641091a829fab6035ea4b123713f0b6d3a21a7658d774c723ae48490fb3e6477add437cca14de9d2aa7ace890218d3b8915c08db552fedd384584c9a3ded26224053b295}
\pessHexLine{56d27d371d09c909500d02350e8d933f430a6083fa84d1d5422420a45a48d9191ba456ba3952808efc13881f7b38a137e05d198f399e56bb9ec6aa6b7eb77e6844830e744f1288eda26c667eb8c755b9cad3f551196f18984cdd2835421cf9b9ac13e32439084caa003883a3c632ac466458b035cad22bb90e21e029a0adf68ecf5147c508e181c41cb1ac98a46eb48792fe731029ed8d906ef44654d1901bb6}
\pessHexLine{139c22b00a2a232e83204a0e0b5d4e2a37bec6a318c014bd8e5fc5654f0c6d84698f2d36d216870601da1b8106f52bb9326439fc37e41c23077016e69d5875000d49701717fbc1034cbcf3881d90212aec23d7f58d7ab9d03bd2c3dd1907573d1848f7783f60af134ef1dee2d2417c938ceb728e387314f73c12b788c51106e148c4e26838164b574cde6326347026053f43c2f64565ac2df3ab34e798b7fe63}
\pessHexLine{3063ea5f5261dec8589865c1ba08b39ac10c58c6cd7d3ef9f84722fba513aa65d10212832754483efbef3f49bfaccfa9dc900c34e2e994fbcc17b041f011a0f9690a7644b142470a80f20138d8483adad272b81f98b023e79be4e288d442217e408a61b3c04a32dcc73acd7018665348048e261972e4589ab13820cf708a03c68644a8b7b2b052241fa8764740f4c9168c62754e120143a16642c5feeb3f599b}
\pessHexLine{5f15596c0bf9639d6ec06b93c1a09429258ba401975e2f5b39633d565a9537b677b143b31b3959e7377e5fd386539cbd098ed08723521c63526f3dd5715556273bee6327dde9731da5319eee74d5f8c184c7ddc681aa89aa683fe771064eb16ed10dea18e8fdb15c07b4ad0ad75cdb026138ddaa09b6ef176ed489b963c9cfed42ea6fe4ee5a6576ddd74a1682e9dd1add74f6a0431b79647aa41883e287cf3b}
\pessHexLine{aaaa4a430710f841cf6e17439bd06190c7b170385b12c8f806d6683a174a94252cb5ca78fa276b959e26cf77c9838903f4a914aafcbe90670e44c84d6f07263ea09ab4ba4ffe5c1e2acbb61b2243efd451efb6fe58f236eefd15f70da65928acd7daf4590959d473e5e07fe4d1e9a38d8d1d98ad1127a653c0595447006dabcc28922f60b4d01eca4d917311a55f0fd86ab74822c7f57233e9670ea9934cad7b}
\pessHexLine{3457e2ac271a899e6719db60db57589d26619de0f410f824c0e31d7515d542266591edb05e1e66a7757ac7994c42459f918a613441a600902be72cd6612b41378be1087c171ebf24781beb9a683b54df6f994a795766232ae2e29f3df63ec031394cb40b5661cd01db3b027cc69e8a24a06e2350a65807e9e1dab75ae0c8e60f2bcd884b60d533f6947dc2e24ee5c3b2882e01780a2178e2e41ab61abc081b1c}
\pessHexLine{85c5dbf3b06e74e15d9fdd8834e35725882d8f457bd81c0bbe3021c089b877d08bc602530bab1c03cc97d307593d070b68393dfa8bf7a560c5c2caa635f2e82024309a122890977240d9d6094aabb12684511d1457415ee4b09b21b603966993dea4cdce5313c55e622aabd9a201c919e8cd37652507535d1d32c79896023a639b68b12f36599ae49bd83406fad8462a7300b20746192512a2d1924033cee5de}
\pessHexLine{cbd4f32375ee017a86af55cddd7ae196d9c991d4b28b2c67173a054cb4ed5c2843d1fd963f412653ff9f7044b51cb967c0c580d9e4b444c76c728b6528fa3d309fe25ca9f828d0f1a13316a70dc786958c83abaeae32215f9c95f0cb8fadbe24ecc742fd0d6c4b43b65c00897fd3eb1943dbbf32ad59ac7dea9421f511673c42f5b8e8214b727982b28fc78741ba909a6b0832fd48ea3c8926c2238486335083}
\pessHexLine{d5535ca0e6d915b200d0525a036e6f619466ad9004e3a936b85d58b26be377afa553ba861b3ce8fcfc97454c37b9e59bb57a2d957a61420bf9c12aadb135154fc3fabb99385da7cd677a102caca786ae75cd574908f97bc32b0be8352307c1926b9a76fff51f5fc836d6732ad76ca5c719d9ce6aba2d90216c802032d33c8027c3cbfd377f7fbb2bf8dd15ecbd072827ff1cc57f8d8fd10f5ccf737e2236ad8f}
\pessHexLine{66eba3982acf242b4cd4d9f4a30fa5f38678bbc79097b02b9ee2d618bcfbfbcc3773f4221e3b9306d21b32d6aba2a6ce1e2618f21a3a3db7c07e04be05b0074b471547efac228213026d987ac5006277de4070c0cc731fd91efbc8391feed386b2165512712a0c76af72048597e7de992a238591c38520acf170913d1312e91e570fa067c798243718466dbc26ed3d1cc587f544734cea8439d032dd2626ec4b}
\pessHexLine{972899e58676f262c2d8f6ad6802093e1381d972c189ee44b02453349621be80dbda58565037f1f3383e87fb805755619b5a253743c45ceccbabf88d5811619a7d644359f0d77f44cf3b37f058a5fcc7c26a0860af3ac3024a7a2eed0339700262c7a1a543db13100fef21192a17d75bdd13a88910ff90203b7916b8a300e2b698ea247e64bb6ad131ae0ef8ababaad80cfab640800ac45f65f7ba0b984d9f2a}
\pessHexLine{8465463a4c8264b1a14102cad23cacd226f1940548a1deffe15fd8035141602624cedd83a40b508930837d9225a2ba045400081991c82b61cfa865206637a40ba4512255102c7eab81919d2aeffd209a836a83906415e2f1000cc5fe3ba4d87f6b14fb6f4ab1ef1ebba0bfa07ec3305f71b98300e1033b601c287fbee6dfe78ce8dd11c14e59a09609de1921ee2acac269235bb52b6c19c4332ce53c70df82dd}
\pessHexLine{90f0e9c3674dd7f5dcbf1ccad26579e4fb9aa63b874f6694e8333a8ed94edafc5d67c5b45982999ded93100b88a3025627c631c783e50233d9ea26ad5d324d86b5188481d5d08182832f50b43c65e43f66bedf6f7ad4d8f59a1f3bf27c64132420b3a0b5de7b84910f36c2f7f11a698877bfcb633773bb2dcea2f4003c8a2d0603defe23f1f6bf7bbc7dbb77943aefdd6ff2450b738f12118f7cfb11ec4945a9}
\pessHexLine{434cf79de9be33dd178fece9d8e34de52b3c68d79cf94d1a8343ec9db5ff509eb5ff409eb5ff409ebd2e3e1cf2916387a017b8d5e9f4071c70eef9706357bf4b4b9e50ca161858f49baf5fcfd86b518423e8ee99e6c31a039af25a757bc822d61359539625707120da61a5a05c9e874e9325ce5cbab540e77cd45e710b91a27b3e0abb145e41405b5ec04d9ac72d7d291b401a7d832057e4eb40bf849d2ebb85}
\pessHexLine{380713be84eddb92a5093bfb112d2d0f170858b70abf94e544aba0b874f2776e534be86215513fa12a4a6ed514f59bb112a22e223a0563a7f9c4aab05b003fa72f7eea81aae7057dabee05536f2f1549187d6833bbc44d87da50885876e3c416a22db146d096b35f714f4cc51dae9fb0441d35585363523b8a47f65138aea91ab6acebde7e29812463a93c3b55d21baa310e5730ef3cdbd93bc004918eeed1ba}
\pessHexLine{46dd404b125cd409110e80d28dc0e66c5575f469a6e92974aca8cc7214f6408702b5605b07542dce2626db414c902bb423b9fc780876dca15a0a44b56e2b1ee833de67aa5ac6dc260f61d8a3921b00a5e1b0c3dc4de21d3ace822ce4223f1bc973f1691d62769c54e74cf3bd41c6f5cd7dc9ceac95d32b78f00fd48af314bf709b0b76c8f35bc9666b3cc71f4560d61f340ff9ad73db72b5848ab6d15f3cef4d}
\pessHexLine{0cb38c266aa6cb75a7b67cd54300609decdb60d4d9b5b1cd819335c7b87b368f5141dabd0b9f1964ecd64d8d0c1e80d313a085ce09e530178acd540d4fdde324794d67c5eed11e1b73c3b27277a71caf0904106d728a0552b07200b84f04657b711a6aca2943fedc4d9c8ef9d60079ab241e5c5d227fc8f28fd2b0b7a05d08e2dc522bd32da58748e71459a39c6e3c63c7dd29d20fab49c60bffdff04db647ea}
\pessHexLine{a24eddd303366177b7286e76782d5a3c7a741c40881d768ff7af07f3c713a2e990bc3d115d3c5d2a51c17417bc95e30853218730deb573d259a4e82ab8568a21453f96b132449ff462f41b794a3bceb24ea4d7715e4f3b38e62b74c313678b702eea0edd16d5d086753eb3cd750c7066db5eb7d7e9fc4db932799bb163aa464b191f24768f05b00733bff8e2e41a60c0b8f7dc9ec0f6b280cd24a9053a317c1a}
\pessHexLine{9ecc3abf37732e4e51353e7b783d9ca774fbad1ca5177e7de46b7ac68b0c6e0ae84b95c71a821dcce83bb5c4fba3c39adde5153b77485292c18ab447a7129ade9f5be547fa4fd8cfa34b71dd5dab7e3d1d6c50d2553a11c9ac4add13d6ad2a2ea91382be4067f54beb03a2fd658343aaacea77579c82c25031c1f96917a78a301dac404e0fe29e67d5273dbb35da12982064bc2bda048f43d71caa0dbcdbfe85}
\pessHexLine{c89af0486d70bb4b7bb550a314155fa7355cd483556036c5e3fbab0033193aaec188083795f5cdc7342fdba653169a1e5c67d6e1a81b2122db6b45765090e7d156c189e98ad3b25f719a1c9a4c184b3c02fbd776e22fbcc96b96bc9e38c584b3deb186553ed7c37591b2cb8a64be1866c68cf587fac343855a0a8c96b4cfb06b6ab6ebe8b5212434fc93ce4053f6ce9a40776059d3f4efa8d8537a95f4cec2c7}
\pessHexLine{95d199ee6813bceb783823b1c85d68097fb1721250e54428b02e952c21f2a973fb09ee32c67f7bf17f00504b03041400000008000000210036b221dc400700004d14000022000000757073747265616d2f504553532f436f6d7061637442697453706c69742e6c65616ebd58cb6e244915dde7575c849032ddaeecb697ad31a21b7b106acf8ca5b6d8b44c2a2a33aa325c918fc98c2c5735628746c312106239}
\pessHexLine{1b1620b1673ffc89bf847323f259af1935129beeac887b6f9cb8cf13ce8aa4d1d2f3ca66ae554c2a2b8bcad0ddcdfbf7e12f8bac14b1b956b151452eaaed21a13b511925f4b55a2af3bed4caec087d214caad53cbc1646845f0a13be55e649d5f288d86db1547178f375a3d6e1e72a0fdf8a5ac59ef78b0f725316b57ca056ad961694e7bd9cfdc4fb29bdc909481ba1a97478660903a29a11d1a2a868aecc4c}
\pessHexLine{2489326a2d6925b7b5e7dda792e2c690aa4950593cc98a8a0599a7e29cea8274f144224f2855cb944a2563595311c74db9a544d58f85ca0d1bf5004b31943a2436382f9a3c81af6646d6462694c8b84860994d19ec573067661f655590cce61288f225894a7ab8202ea60c9b012295d746e4b80aec58c585dac804d7ea82010923ab8588e5393e63ddb0254f54c054894ae92d69512d0148b1f44ce68c0378ac}
\pessHexLine{5f2cca3af4662f3d2f1799ac11683989fadb2e9c5e51ca9cea18ff25f4562dbf2a65254c51c1816b9c23e65ad2efded16bbadf96f2ecf7f4e14d92c046f6abaa684a7af7e079895cb0a77e237423c9975a43f8f90f7f0dc88fdd173d7ff3677a87df9b6ee735c1e29547f4fced9fe811ff7e4bc8865a9ab012392e0523b8f5823621bb1958210427e514e343ea5ad22bcfc34251c9ac3f3b72d96011ac8e6248}
\pessHexLine{796b45cf7ffc3b9f12000391bfa58fbd42bac5e7963ea34bfa2dad80d58af41764eb316bbc700274461f03bab24223b115845866ea98191bf4174d8e6b5cfd9cedac20f318047cfe15cdb730930a643012e2b53dea8a586250b6525464722920dbe48b4227fd2158898b7c1de9b466f3d5137d48e50356f9ab7570dd64917572847279701acb8a2ef0f5fdbf499425326b24ea76ab85b617444e22b11f297db4}
\pessHexLine{3f1d546d1855ab93c9d67c98959d189fcead0107c25e96d1f69cf8771bdb082519a13ea3acd10c0abe4821a18c8ce4d791960bc3673c7c0ac04f39f96174b51c51f8fe5f36048fc888d58efb896af43738396fcbc07503f2efe89ed05afa9c6af0e50334ddd17ffec6e8290df8cbaef909bd84ec0bba08baddfba0cbbbaf4aee073bcac920e7ca08a592ae7146135e8497e11a7df2052c9ee1f72556f8f76764}
\pessHexLine{fb53ee50e3020085ad8b737afeee1f47d5ce61f6f9bb7f9edb954b2e165b7c7991cba1fedca523d781f6ef9ef2e72b0048db0e70fc2a165cebc3ce8cbf3781c245a3f54d3e91c2211b54a1bbd9a6afa5b63e3a93272ded6dba0b796d908b5c0fd5694fd8582fa9fad67843a66545c29914256afd305645926ce0eb6ffe52c9a489e5f5af0d0ab377a13b2a3a963e2317ba7ef529f974d2f7ce6c9a4064c7ff4d}
\pessHexLine{efd52e403f3a20d06c8e8442a0a613f60feb476a51bb157a5206ba6b57eb235fbb32081948a8f247a70cf5665e1bda8c2a56b2f4b158760e6e0122f36d115cbafcbe08da741f9b639a008bb6cbbca996ae7973a9ed9f61ffbd2e32615d9b72075e7311c1300c8d8d5acef1bf5abdecadba9e785715492837c62ec17b728331dfaf728774d739b2dfa2e2460ad235a3378e6fa9bc6ccc6c6d4718739c8eef5472}
\pessHexLine{a1729949b02426554cb51cb100510395aa07fa1212580837c74cace47b37a25d964c07f5c1c15cf2399b7772dbe76e37c78d507a58bfefd777e6bd4bd93daa1bb6404ed603edecfb8e1104a3327314605a6ae0364fa9ac38366d4f3c98927b45d39a271f13c6b1ceb5325b86d2a62dcc4c8ab355e805a2e1b8e9c20fd99f5607d4391d355528619b70d3fd93d6c8c7d0a802d684619737adc10d9b1a02ba092f}
\pessHexLine{c6fcc8f1aa4d3fb05e5017615ebb8431660236e21dbe89393d35c7fc4bbba1c6dd9959f948b762dd1f4bcdaa3d4495c5d33f37ba16d7d10fd78f9251ef3f15fdf3a3ed6acc44ec2153a2ebca2726148e3ff8ed671d6f1dadb579da677537a8c0dca2dd000613e2341e67b645f7bba94327e6523beec3e1b9c1fd151e3428f0d5c0f56f556d8e9592a52f2c10168bcf731700d51635ac9c75b74148d070b85b61}
\pessHexLine{c7bd1feb2d089d0a86293a4200da982f4dba03c41f63c44e10b662a8cfeea83e9a8eda8d341e0e9fc47d4f4b232767f97a77d80e3746e6f28367074b7faeebe6d6254ca6d92de0d21597a9edd8985a3b9e2094dc21e744d694fb97340fb68317c88b042fb91ff2d49756ea0048abbe0ff310201eddfcb05f4b9732f6857ccb04bf9d08a36970df529efba0e5252e3a3c1e9276389cf2f191c6eef2cdd74c7cf9}
\pessHexLine{ef0fb1a8cded0d330fcd3400be7d0512700f5f8df2aa87b9c371ff0ff3abe565279d71d211cec0307ac7c88178c0d7e18983b0bbe5109e2e3a00c2ae1adebbdced7ddfb98dfb05ffe1036d25aa9b38a6086eec4a793a2c83a9ab839dbc1a5199fec9b74b6fba17dff84dd8ef7749d8b530bc238b05b73b1e092d633f6af9b43974c283e67a50931a8bece4c11bb36cb4702fb9bd4cdf8b671bb451f73b839377}
\pessHexLine{e8c61927032b5cf22ecb266ecd66f8e181e3064754e2c24d6c22fb57a29d710e62ed495e3df4b7a2ff02504b03041400000008000000210091cb2c3dfb060000031f000026000000757073747265616d2f504553532f436f6d70616374426f756e64617279576f72642e6c65616eed595f6fdb36107fd7a7b8be74d2eabab6d3344e5a0f5b9b152b10644553740f8127c8126d09954557a2e324ed803d0c431f}
\pessHexLine{870dfb82fd24bb23a93f962559695cec610b90d426ef8e77c7bb1ff963e7dc5b86cc3016cb4918b810cc173c16f0f2fbb3b3ee2b277afb8ab9fc82c5573ff1d87b19f359ecccab449ff1f9c27105497d1707c29f3311b886f1ed39bb5cf0848d41eb24cc15018f0ce3c1fd3bf0da67e02a45f0701d8fc55f2530e1cbc873e22b102c11e0441e2c1ccf63defd8439b1ebc36ce9c45e024e02612058ec84b0c255}
\pessHexLine{932edc7f6018913367091a646b6e3dd526c93dc3e00b16a9e9d7ce246485c8d4e859308b98570cd84898b0f9823c87b973893939660be1c3a0d7eb95e67e4027c584392281c17e8f7e0cc36353a0e8e0fd0a22388523f8f4dbdfbf8099457a046f302f3ca67138b5c0f4c153529601f8637ac12c103025791c7f1e441059f821759bcc9a11dc83431c1da14a37116c016637668e0766d36676631c9779402ba9}
\pessHexLine{43965aca82271f0ac69c6c63f18bcb23dc1df36920d0f52e9f9e3a020df896d5a4345f8622588457604e6396f8e4f3d1884231dfd28781057dccca151543e0313465f2d00315fca0d93496488dd53d0b7a6b56554aeb64076bb2d6cd73e0352b852c496a56dfb760afada728fbf0a69ef61a65d8bb25f692ccb82ab403ab666d9c78d47eed848558dc35a686161cb40d79585eb65e6ebfda3d8f470c6cd590a8}
\pessHexLine{89d508efa3b41d555fe56d04caf8b068ca3084cf78cce6b29fed0b275c6e74b5bfc28f3d78022bebd62d6eca159274003efdfe27a87223eb474ad394d892ad44860bc6ac2e4323a00da9a8adee8c899364728c7e8ea4113473275d4cf9301a61bdc0ddbb7a9ad6b9398e68002a1ab6e05e6612a08c1ff075eaa90cc1ead21e557418edcfe40a0d25780a018f1053ce290d9d141365d41df871a13f48dfd78fa7}
\pessHexLine{54329351c9e948f79288bb36f542a9b87a56a776aedf3037b09aedee35e83e6c98dbdf62f75183ee4151b7b295b2682b67fb5bf5078dfa7b5bf51f36eaef6fd57fd4a8bf3dfe21ea63e2ec6b16f30e60f561417b4b979dbcee602ffea5be1cbf10587713ce43e644546276984cc05f8dd1b8eb2458cb1b8d054f1e7f239756f33b6fadcf6cabcc2ddd57e7feaab1730a318f4bd0e8f23826d8ff1c7054b04638}
\pessHexLine{76ad2112bf918d53c4e63e2a0fe06769c027a8f4b201ad37d118fae9e3af1068e83ced64993b0fc6688652725dd294497c2331fd0891435ee94ca94d67cdcd015afb434114b30fa3f2fe5ca7a2d35c54174b595455caf3e09279279cbf5d2ef02fe2574449f75e441ebb843c0c6bd767446eba3b77f0a49f2e234cf1e81b7d3ee65bba9e64ba1291b963983a61c232f08e570ab5f5414ad5e64ff1f7ba03ed1a}
\pessHexLine{c2964d9087759af75c61335758b738fe01223affd15b55dc5b3339964a099f3319a44e82ef5ca0ab54584197b2562849159892c08f4137484ec463400333674d5b4e37861839c266efc09436a9d6b3c5e83a8bcbd3ad04a95520828b405c59dabceb3bd18c6db476515b1deca36ccbf228e404cafbac0802ea70dd9aac8eee182a0c9b72960dd0c6ab91ece0f7994253bcb56394125eed603a5583c9d275ed88}
\pessHexLine{69d0450268cbaae9688fd36f4f117cba1117fa7b665b8e8b78c96c542598fe63ad876c242115a3e8c978336a2d42b782545c7012974acadd399731f0a94d98aad127b02a267d4249ba7b4a0afb2c6384293826c135cb008f5dbae112939b43911aa7da07e1cc601ae29f9c0c4ae7370861bf5f62842d080cb9d186c3d08d427ad3afbb89f7cbd46b97248572b0677d4122976d8182aede162305d76456f6ad1d}
\pessHexLine{5237b3dd298c5e674e07c919f6dc2db8d906cd6be0660765ce552f37f877a8e3a0e26541b6d0f0163e1cde80b1a3ecb04d8a0e7797a27eaffca2d2e01f091fb671900407db09b604b9570d2c5b6193a6d9fd5e35cf96568a44bbf226d9023955e435e8d98e67e7b02dd7cbd65933ba7e972a24a1f24265a62b938dea6bb9846324e29993b4923cc4d7e9f91db3d4fa451de9e268f336b90971459b90f30b1959}
\pessHexLine{16403501cff2732b165e48d97f8a8ad7ce0db7d83dfc9fc6b7a0f1f5b3dbf3d7efede61da06db3230d5f7f39485bbef46e506ef80dbdb66dbf1be2afb07a8df9d7a3750ca21562fb1adbe53f05ea1fe3585c1c2073a2fc16c0f43b00c3bf1fb37c75a068ea73ce046dfe22e7eb2ad5e54cc7d23369b6b8956531f1650f9994ea51beb2e3241d14d07896643c9f15797e8c4aacc4ea0bc74dfd714194bf78a64b}
\pessHexLine{ce7f81bf181a358ae2c7d467ba608ac43ae7bb99241337a6d28208b4508b18b594596c10655120c84287829f72af432a4173a3021a1a7d049b5b9366ea7644d48fab06698571ea7a287264cacaacf2ad247f0761e57710bce8a1c33ecdd0fd8da4ad4d1ead5f02144cd5bd0e6c3e20ac51f9949e93ef6df63b46971025d0438428869cbcf67f84ff01504b030414000000080000002100fc2e601dae0f00005b}
\pessHexLine{3c000022000000757073747265616d2f504553532f436f6d70616374426f7853706c69742e6c65616ee51b598fdbc6f95dbf625e824ab6563e90a7b5b76d622741b1ae6358419bc0d83214395a52a148998756721220408bc079ea01147d4c5114680af4bdefe93fd95fd2ef9819cef0d04aeb4dd1a2b6772d7266bef9ee6b46cb2cac123918acaa591207225eaeb2bc14cfde9b4e27a7324f65f2385bfa71da}
\pessHexLine{35fe285baefca07c1c07659ca57ebedd31e9dd2a3c97e560f0d31772b3ca0a7926d4dc42d2eac1205bc9541401fc178a77e3f30f5732f7cb2c2f0683d45fca0280481762b699ae92b8542b79c8cff3eda32c976d02ec37d332af82b2d2d3a6a53f8b01d2f6599ecd6364c6dacf637f9648f1f9521c8bcbdffcf14bf1f9297cfa68bb92b7be142fde0943c062f9419e552b717a361884722ef2f83c2a9ffb61bc}
\pessHexLine{11c31026bf0f9b2ec5e5d77f400023318cf53bf81c3158f8b4a8dfd22b717c3210229e8b85782862514640db3d219342f2cb13fd32840f7744246eebe1502c06037f36cbe55a3c475c0e40e3f8443c8ecf6364aa185a84e026d188e94bb28b4759968785186e6e94bc0d3c7410b8810f6f0181347497718800b51f0689bb7d28dcd1286c90bf88844c832c94870839c28f7761b368c4781b66878012e022c493}
\pessHexLine{ec825e16cc73f1af3f2921f2230868b68589b99cc729ec7df9ed77b53c3693b59fe0b4b1f889a77f2ebffdfb58c0348b65ce3c181f01c0efff29e2b4cc33203b5a3c1005d8ae2fb234d98a176683b1884be9c9975e22e7254c3b135511a7e7006f9583f1e5e5165843a07a9627a557c864eec5f3b937f781990cd1fa08162935d8a77e395966a19780062b9447228a9ac812db227f2d4594024bbfff074b9338}
\pessHexLine{25b2a53cf7ad1912662cc4e5377fe619a9f4b2b9775e6a3088b7837194c28f3c73f6a499553acf92d056c4da5c18143a25a0b4101771198928c900d04b1a0250355ef0c0a8a13e68c9a0b25d7ef35763dc802a72238cd7c07b0fffcbd9b2f16d424430978c20e2d188c00b772bb90197e90a8c7439c8963352a86ec5adc4ba43c9f7b1a7aadba82bf8701b08bb0580639eb0465c6010dcf652e3e3013be2707f}
\pessHexLine{13233201dbe3a61dc11ca4c032255c3583579562b9c2463d3dc449da262f5f7fb5181b16a119f2229ebca0c90b639ab596ccb65ee017b220e11f3357daf6a1e0368c2bc9b419544658937ba8f049c6306ae8f225413f21e80cbf9a15a568d8b1d9e830338c66ae9eae91d2b56bf2da76f456b52d18be19fa5873818ce61bf9d26cb966ad0ce5611e56897fdd967fc38fa2c27eb8c284430c1d1fac149835633d}
\pessHexLine{b9e72807bcb86feb07a9321b3b18193a594747f472bd6cdcd0ead04ca329b029f8620047d69066a96c9bc31b851ce64e2bec388a3d543b306eb078335254748d30374e94dbd20630af52b929492f9497543b5c6912e205a905ef34ae338db3bd35ded2451d7ef652f68e4dc796733f5370d97deac0e48721fa62e109cfa051530148d6506d5046aaacde3f8c5095e9847d5205de91d26e8cd8d8ba51f1fb9540}
\pessHexLine{5b42bf3268d3d0501d59ece4f1de7e89a0e617e245430e3cd08a70a822389b393216a1e36767b8ca5fad00bd204bcff377f27362cc40439a56b312d2fd09aaf4b0618716f9b55479cc3bd477754875df38d6903e2fa67cc2d5826a2cd6b5e0514b5a74c0a89aa605a84c5841f2816598dfd4d90dbd5139ce6c60c70919988ce6a4377ac23643c378cd6bf237ec9f2788ec244e21f06d46a349b15d2e893e1619}
\pessHexLine{546a214a469b1fbfb544a6ecd67249f82788fcf45c8a8ecc999c0ae3a727a3ee2031da07f4b830c701580a6ec21f86f47a5eaf2febf46775025b21c7ac94e0fee49e35a77f776d2ba0f89c2c46d599bd1f438f5033d18417adfcb96783dad53948ddc74c258acfae2798ae5a8558b47e03c9ecce5e1c3f65a72fadac0c157eddb5ca7665cd5566becdd01f560dda481d9a00b6e48e4a84ce7659251ed722f372}
\pessHexLine{6c2a134bb540252247bd545cec42466b1004c63b4747e29d101c740c345e4894820c81074b5544a57e59e5a000213a3b8020e7f33888655a02bc79960b0993643e800c5c9ecb5cc01b3f9fc565eee7dba32536b8aa4204db00fb4da047952c26e2e80e659af42886bee3ac4f479ddd8563718adcbf7cfd7b016501762d2ebffa8bf0752945caf34b42bee882b8476fe2d4aaa44cc914a96d54b9e4dbe592af99}
\pessHexLine{d6196ef6c5618fb482f9e41bb7ae9ffb5386db4a0d14871deef82a80f566138d2044305438bffcfa77484221cb092888ca018a328fad886e8d538c11f93ca92b342efa95cbd9a85a4e891248eb8e0e7afc769f93c2096d22f7a8075db76a598af21fd74e80bba1da381eea1190ff053a01fc3516280ae47f8a8f7a4edd6fd1dc798bba94768be316fc9c98371c71b88ce4dc0e760037b16c368474de6d7585ec}
\pessHexLine{8820cf067dc1b89f010d2ff411601e708319bc8d6e6ca3e6c87c8e2de8b8c07cb1a00eb20cc7ec9fc01c05e445127cd460965569886b72b9e0deb6f0d390a6706259a5f14bb41d6dba98612d57591153daa31d13255a3766d6aaa1d1ddb69f4c792fdbe287edfcd3c93d4fc505785cca96d98641880d6b8631953cc2989d909a01af5eebbeb040b859b5d9c573325c9ac98e86ea1ac75bc110c6ab53b9ed1e24}
\pessHexLine{7d688c76ba2bbdc0480ea6d75254f60ea890fc5ec93cdbd1858ff025f797eea98edfa2b739bfab137cf9ed77904b41297af2637157f5759d6694f273a807cdc6be5daa3b5d4c93e50face6215a21520591decba8a877868a2a083c5063aa89cd08ce9d7bea37f0150c1d2417a32809a57bcc8b855d472d6732dc591c77328f23d71efdf788969b3eeba8a7de628b6946a8619c0649154a98ae5f860221562355}
\pessHexLine{42d5820f718c612999b58a97de0cd9c98f5b654bd55bb6f4a6c29d5e5127a8bb13d2665fd181d1aa2fdce4f46c7058a5718d3ae3201e5ac1db65e2dd3dd9d711a00fe79f0da49545df04031b58eee420fbaba2829cfaea934babdf7ff9fab798f6bc7eadd32d086cebc93c4e200e8a213aa5053a25427534e6e3496de3ab6c55253ec61f4835821212f62b3766f9649b676629803c11ab04a332dad92df55b51}
\pessHexLine{6237a3544ee20791711c218968e81e5a84fad002dcd22dc5d261fbd8d54ca14196456b7ddd08b38f8f7629983acbea3caa4a4a7500d03cf4ead304bb2149d5567a1d55bd9ef219855316aa428c233c8c4c590aa56454a096f8f9b9b8ff40b3ea814ae850600b8460a5b54ad94093753d6a927fde9e3462acd4602cecf9ac9c562796a29e576be32147e64435bc269f13f879d848914e109839a31f756b26d2d9}
\pessHexLine{baab30095526e621d8b36e056e077371d2afb2ce4d81ff09d5b57b316faac636b4eb39d4363657eb37aef48c229f29695fa9bfd7525ccabcde3cd324aa3151daa1d7b6ea36d1a84b705dc7115e6e7e38323d769b449ac85123a2c0d19b3aea94b1be97f2dc4f3f7bef6585a5e181f6db3c2ebcfce6d7347568c795481d100e612bde86593129733f2d38f11cd20091f2885a0e909d3f8b0194c28b8721694fc4}
\pessHexLine{10378846237b3d40c005b05a2fe1417acd00eb7639b1e915f2e8156167747548aee4e7f14686a4ab800e54091b0fb1aa0292e008ff70adfbde06d2fc002a3f2c8f8e4abaf024d36a8917afd017029624269026324897c5b5b44db18a007e96aeaab2384400e209a87e47a549bcc6b149367f3f656a7305a12917e0c1d0510025193c2f10b95555d428626b6195c8f2a0339a4d7f89b0a11cc862815ba7d91d19}
\pessHexLine{3367ccf42de5d2431acf8c45f0bd9e063902bc412f951ed91bff161bacfeba684e410156075bc7b049d568f2940069e21869a28576206a26cb55de8f2f9ee9605f642d3b114d647a5e463781a982e4a68891d56db205d2d5fea10e43fe23a8ff83b2825281af2b847c9d309bc96d415d1d4e608fe659950b6afe9059b88e7a46d71fdfc0414f9d9b0eed1236523b1cc3cc87e23ec677d75234a3a6f0b4c3b93f}
\pessHexLine{146fc384669abdcbe58f3b927900564782f635d089c314cffc45b214213717220a73d9f35194c5418fd56bfe9ab6569c86d29c01600b29bb98c6af244f83676ed8ad751f430dc3003604e3941c058ce9654a520854f5a310e1e35a3769bb5bcefca99909d9b1ec14adbb0ab56386fea946f242e6161627b0fc573485d57d1af8a9d0ee30141c2d20a32a33d6ec3807079da5d8b90ca40cb117fbe9f4d331678c}
\pessHexLine{dca144587c2ce397dc0745648b52ed9dcd45799101a4b2c4d53801ac020c089f58d4268a04519615f220236998053ef2f014d74c9f2aa635f419638f5286102d4b693767934b92203c7e41ad1c503327754590ed2af49ee3569cf1b3c675bc2f04664222ad0103f3395f267e3fcab382bade219247950310e2e000726a4df766728e179f9d556411b4f1c801907325d10441af65d1b9b3ea9fd44ee5a1a03974}
\pessHexLine{2cba2293b1a6f1100aa2599fe374dac7229e5041cd846defd42bc08567e7f735fb6625ba5dbcd0ba82c43b8c310f879f0a221e2eeff032e11672a0c00b2a7035e8970b40ab369d11956756ee44239eb16beede8d2c16b6b96962366203ff5cccc69df48cf1308ac2349d7aa63aba80f617c6aa221fa20ea65f9ca18117558919e66874b8cce91a98975f0e9619d8db14a64021210b3a6ef055b42aa49f83a855}
\pessHexLine{d0c24a83f2b962e92709986709e2126f3fbd33756216a3e215e0328aff8c390eb42a04284be508480253d041a3866e940f26ecff8289f67f3ae6d39680dfdfae08796d085704c0d064732a1ab6321727951b7651825892fb1ff385263b16d2440c85a0a9dd6bedf0b2133cba615233d2b30f648aa7536225f323e5aef5c9c56772fb80cfb4fc140f3b727cb52a31fd078588737d6055405c1d141979c5235824}
\pessHexLine{fca2a8967459875755692a03591478a4a47d3aedf50b3e5399371569ffc376ec67c0ac852af9ce999a2768083bc0da29140858352fafdc947a9bb4addb1d3448745d6c46f830188f9cef2b2844d541d07e9862eff65aa85add9c9da8d2062eaedaf215bedeee7b057d74ec7d0483cc6a91a99c063b40f22e505ad1a542947f4c77d41497df4228b70d217728bfedf96285a58173737dc15620844d70afbccae0}
\pessHexLine{4813973102fbde62b030b1f7b7a1def01d87fe8b07aa0f175fd1b0bbba5de7f49963fee2c4cddce3f5afb8376a2e8daba3727329c0fd3ac460ff665f47fbbae726af65dbd3fe83faff4e3bf9ffba0ad036ffe67d802e5fd07d37a0dbfebbae05b4fc68c8f3d13d18a1b20807ba198739834a9f21ad8b31a9805a09526bc8c54a4e442ea238c102aa540514965385bfc49e451ac06b39d0cd0b4e0f39ede38cd0}
\pessHexLine{dc4b517d0d13a2a9cf485fd8fcfc63f18978229ed7df741c3e86cf3b55e5635aa0b512abd44fa889fab1d2ff4f4c108be6acad5b54d32d28e9e389ba6c21c5763fbd64ec5a0ab7a5ef2f4ef4950104576b5c92d35de3c713f33c9a2cfd9590fa4eb1ab6f5be517d00deb356aeccc9c89b98a97881c96455bebdca4ae56f0bc007fa4aa53d4ed66c0004f7cf19233debd9a80e389b6e6823bfaff08bf9b30e1e6}
\pessHexLine{5edde7b3efba6b8a6d3c367c4d9b198b059ea5edc424f560eb36bdd74fb622d310ca6d3bd2dde8c7933a3520b10d061294abf38bb9ff06504b03041400000008000000210036ef4efab60600000012000020000000757073747265616d2f504553532f436f6d706163744275646765742e6c65616ed5584d8fdb4418befb57bc884393d69bddae7a5aba2db470a8444b84f7b60a96e399c42339b6f18cbbd9b2}
\pessHexLine{484820b45c9138f78204fc02eefc94fd253cef3bb6e3643f5ad11352b3c9ccbc1fcffb3dd355a99a5c0741d5cc739392595565ed68fa45144d9e97ab2a49dd33e3a22a372e083e3dd5ebaab47a462db5d5a933651104fb7b1f051f53a473de2896e4324da9672797cc734d9645d0a22e57649ca579a3961a224f4068d3a4a055933b031a6d8531d74e2b526609266bde60b7299cc94570a1d7ae3d3a2b9b5c91}
\pessHexLine{5ea75aab209ad00bc71405a50d74b82ce9e812d9a73ca997da3aaaca335d53b9207756d2c2b81e73ad578929b00a3cc0099dc8ae6bea0278bc295962e96b32058da2fdc3309a8594144ad8ab442990d5669901b64eea3463ea00ea5725f43e7ab91f41b9299c9dd0ab92d89d858661499e9f7b74a44a8640c6922e9a95ae1376c4fc5ce4b3a726c1de7e1014c94a5bb8576f87aaf5aa75759302b3a6e70d9c94}
\pessHexLine{e95a0704c44aafe988ae7efa0dabaad60bb38ee0db7ecbfbaa5bd966b14b909767cf387a7e1d28bda0342b91117085df1cfb2fbafaf957fad2c0e46ef155c599c27820e782e2904e6774fc840a384076a621293a3a2265b18d1de05dd094ee63f7ea97df2992c0ca3ed1a8d51ad14828c6e01a4f564945a34583e8b3e0eff075665cd6997d4ce9c4ff7c400fe9fbb188d239a4d872a5e9eaed9f07a180c03f3b}
\pessHexLine{a9ea123f60d53e4dc793bc5c1e5ebdfd2b0880a1448eb456c77a0d132d934d3bf3478addd399eeb58c323e3ea0c790c50bf6d5d45bc56bc5bc973fb0a19797501e021f1faa8e3b7a098a88d9d9580f0e8e96d3abcb1f290da977c8541ce86d4a71fa47eb32d69e4e0641c7d1ce867899b7a35ddafb58fae4d808bc85807f0d32e77888798bbbcba563efe5a138eff016a18fd9639691eb6289802294f3739fcf}
\pessHexLine{8df41f3679a90bd44a6ede70294f25f29256059a06b2c1a2b17117802f3f21f86699c8695a16167e07bfc9bab4cb92d7a87175d0864cb1bedcc5e5226eff22db518f4aa746e996e8a18fa39213d635f6b19b9fc76962d1bdb2a992a0f7e92cc7fffcdd6a730960fa187719bdf19ad82b52133ae5cc92ed98b187dc37e3c4da329d5163d97658d8fab89c3bee24c86c2448c69f8a3f96177569f9bb2a796b8e38}
\pessHexLine{e0cba835929cd599ac15413d9cd1abc44d58190600ac61078dc52aa93898a0d9cdf081ee7d40a7999e8dc7deba5620c7b8906a7b477d86f434be01b16c7abc4f632e492f168ef41a7d1d848c8c9966dbe7efe53ff864476a59a03b7b4e9f82c23beb7dd4e59370e8350f3d18f83e1d25ec65f43e1b5830e3bffc89423e4fb3a458ea4d236813f90619b71b1952bdc8c38e527adafede9e4c390f1cb3492f311c}
\pessHexLine{01c360ba6046a250f7e63c6b8d7232ced0b3fda8d8e3c98c42a834e256a47a42184d5d8b54e78932698c491ccfcba6506d9b547da3bca329b67d4f623e6c7d5dd3c3ed80a40f1cd2375b2e0dba569749f7c87c1f95df2c20db697287d89304cfc67d57517dc883be1798d72d5451c5a45c0dd86eab21c2a7a7e642dec5d5ea1d30f36e6c752efd84354c0a7daf97d188d54cfed8cbda12f680fb4d27c7c5bda8}
\pessHexLine{0d6035e057bd69d4c678d4a107b359485f4386c006ccd0aaeeeb17d5c28983ebd8aa2f0e09c9b857348dee7540985464ca14da585255c8a64d0c6fb7e6fd21b27f2e9e4c5c9d1436d6dfd2a8834931c50c6ed365600a42649c796ddc7988c489858ba3042fa19c7d4be97a495fbf7dbb0387ff5ae0560cb6b1577ba793e095b117569fd1292e9bb16d5234189e3fe20f31b4c84d91d43ca7a4043fe392b3b8bb}
\pessHexLine{fa9bf2b9d1b9b272ebf388d23c312b5c0519892f3c2ed5fa75926f959d172278637f87fddf5c4f383536f702aed19d1d287de73de43acb4eb9df453ffec0fb4d97c5ff7df26e5f2c5b7ff1b8e51ea3dae1be119f65e0ce78d471c0f1254f8f56d6f50e1c6d5bd5d994550caec516d06684b5e8778a6893f982bf4f7be0080663e8dab98778dba920f78ee9c7d28b6e1831b0bdee89982672e95b94f58ae7d385}
\pessHexLine{705e20be8fe825fa4ab4550f72d857c2944e90c719459b2924f9dd0e0a5e4ba51fed8e872ed74fda4a39e9123c629a9182decc77b2fb7cc6585a5ee577bad4f05d110f45de992635bffd3ee728c81b7bb268f23c960e107346e17eeb63471d72e0eda5f877a607b40361d8957946493fe32ee45742cc57b3935e981db2f876cbb75d90c75e8ff78c571a6cb52f7e07f2d33472bab2ef7e0afab7e4e00d7870fd}
\pessHexLine{0178d3e36fa063f8f093fba23ce41e6e1e683d69ebbe3b7a207e0f054bc549367cf883e3b4173cbbf5b931b861f6d421dd7cd994c4d87e39f8eb7ae78ee0860ba95f049a93e8faff15fc0b504b03041400000008000000210068493e98b70b00007228000024000000757073747265616d2f504553532f436f6d7061637444696374696f6e6172792e6c65616eb55add6edcc615bee7539ca237bbed8aeeea22}
\pessHexLine{170ed4d68ee422b09d3892811810160c77392b32e292d4909449b906023408dcbbb628daab22bd0890f609daebf64df4243de7cc0c67c85d496b6b6b3b59eefc9edfeffc70577954a7c2f38a7a9e260b4856452e2b78717472e29fe093880e934595e45928db8d6b442817f151231635ad1a2c791e56719accfdc3b00afd274956b585f08f2eeae412bf78deaf4f4553e4a59881de560abecbf31eecfdc4fb29}
\pessHexLine{7c92af8a7051c1eba4ca445942b858d04715cbbc3e8b21cc70a4aac31496492322882ca5de23288b34a920ca576192411ce26ec00121717911ca2ac1cf482cf248483c28c2d93a4b2e6ac183487d99d059bef732165048815bf086542c2b08a50c5b28845ce67255c23ca11b21cdf3f3baf81892ec324c9308e6799d45345184892c3ddc0e527c8dfce131f3167910e67a1f5e86f24c54c8c55c48a4139722c9}
\pessHexLine{f3e46b250d623f865528cf45e4c9e42caea0aa8b54943e1c2612d7f0157b256b020ce5379d934bbc120f5ae4699a9434cc044e70e922ada3243b83559d56094a6f8107e12ddede03cfcbc29528511942a95d6bc6b10d2f2f4406e5023f22789c9c7d8e020aab1c59f7ca4ad6a82724e78475327a05cfe0189ec243788906f1b3319c3e8aa2dfa0520b783a83d73112e801888cc4838b5ec1f5777fc22dfffd2b}
\pessHexLine{1ce3b8121b8eab119efcbc600e5f75d341b7fbfadd37d04cccae911e6fc6700065bec2a7eeaaa03b99f6a420dd7de904a4ddc3979aa370544de349a8fcdad2fc1447c8669e8a96e93563ac453578dc0d86518402bf74685687d1f9e6104bbe3f859fdb739cf17dcfbb0c6512ce53016f06927edb93b4ab55d68ce7a159e652ac8c40928c6d07691a1de2194a7dfacc310e3ca9333600ffd36ee1a16f247f8076}
\pessHexLine{8e6ca1d7cb1c9968216ee87b1ce2aa98a6177976261fc933dca3a5ac5694881e21e459dac2a999d2fa9c684dfba4061fc93bba98415d92d5c69e27d08f35239d0836113ed26a7ecab2bffef6071c8af5d806966886743b222d7c9a157555923693b282676ae70addb1ea0c6782b673fdee1dd8e563cf8bc4d2e2085234c056ff85997b46a2599bd65b61b4ac333cfee097a0ccf2d037a6918ec7ce8dea424487}
\pessHexLine{fc12016e54298479c8dc4b323b529ff11abc91d85bbb5461da1d778e3aae0ed5bccb36e01f256d43c21e6abb335b391e8f7d04d0c8b9a33306e553283a854c681dca468cb8adb56a368364b92475a40223c3c35b09f32dfc1d4096674293ba494ea386fc19e5c54b8c48d7ce04bd57ba20f167de032433c7437185440bf91179b52e6eaed66e5367cb3c8dcc758419afe1541b3f492c1017015d434ccf701a9d}
\pessHexLine{49e16c4e8bfff32fc40676bcebefff81728ce9bfe6fafb7f323dca05cfe9ae9b941e2c72c9b1656b83538c6ae9dfae73dceaaf0a24caa18601c348c92031633012ae25bf4c32410c61fc2469c46236815f05862b1a3af40d8a22bf62c6e3a2a11c62d4a10d73744e1c9d2384f6283330109ffbfb6899950c33c3d8a8ace7011e1e2cc26c2152a3ae519fb3a1e863e9cadd72d0b3872971e1728247844581f0b7}
\pessHexLine{6bed74fa09202015483d6e09b360d6a30834419d10e93ab319e57efddd1f90cf09f4e48fbc93c048704a68018b6a6678ec140fa3a13c38d4da31e515f6263973ee8ec504066162b6011b0c9c077916e4758552512ebf4bbc287b88a1cf2718790fd430dbca6db695761b2da76f1d8228f14ed9cb5d84d487c5c323adeab5483ad21ae5aeb23b74ffde8796e650324de5a1f1d49ffa65bb5a29bfc35bfc295502}
\pessHexLine{7bf0f2756ef6a18e925578264a940dd61118112b9c8c90044c1ab30adcfc189225e7d94ed69e943acdf701b35a6323788432cd40571ab877877641b90f4790519c91b56360f8fddfa1a5ef6428eb4180665a67a6756654141ac4133acf0eb53cf4eec7ceb9ef30a2b5e064c2d7871cd13a47b4035b6ce4bded2650762309abe4d2896aea86761737b4831b5a75830549426b6486a6a49a53801f8b0bcf60d205}
\pessHexLine{cfce20ac68a935723c6134c86169c1982d1faba81526aa9634ac92c9011ee90a978d74ef4ae05d62351711976b5859a1b708e4b7253a84cca8b4ed42065813c5d91c0bdd659da676b4e709667fd04d0769b244698de8d263762e05717c7f57d4746067867522dc99855e9f8e75b1d41d37363bc9d5ac7afccff2a82ef01e4a01f016b3ea7dfc916d506791da6f3415ec30eab99f88b9640ec63024f5adb9bc2d}
\pessHexLine{51c7dcaceea5b5b7c767b40b4e76e24d999c6b5cbd74c929a0b498cd2265834437e541f4a92c513819515cfafbf877eaa4462f641ef9cb92169a54669054f5132cf78289c9cfd5b1fb1883753b079e245942f97a57949d1e8a4512d1e3d105bc9a29947f1ecaf3923a1684d9bab1e37636742be7ab575cf67fc576cb5515ae79cedd1118d55c7ad33cc5c3c7799eaada66155678c2cd303632caaefde918ffb7}
\pessHexLine{cfcd12dcf85b467552e0324c4bc1231adb702c223650adb84b63ba0e58c8816e270dda323017294a9bfd36a70e96eec740bf1fd363ee85d93b6a5ac31fd5239a5346bca6a5b4c941f2163358fc671321f7a460a5e575af20774b5c131783c0d68532e3898ed636a8a3c7f6215e35c19de494e81862e087a8d50f07fd4ef126efea07b2612810178cd30af4a94f01a79691494fc613a66c42883feb6b41adde41}
\pessHexLine{b5dab7f65b255a1bd9d99af4faddefa09d4067bb3d20a451476b3cb716e4c94f06f5aa2582902ca44cea8e04f86ed7637a59d8aa27446eedb33b52114c5c4d9477924827b8ab0a44939455a99ec32c52e582c2d19663305968cce1d401d5760776d471d1ba0516978274dbd0868c15c53a5568fb08f37f254e65f43dd12a403362c54f25b97e4872835266aa40155390cf964d9eb21f8c02c4283f4e9ddad696}
\pessHexLine{c757662da74b57b6da542c5fedc6b53baeaf5c9528a55cad2b44474fad10a2a1c7e27af6464bc670fd977fb3386cd8fb0453800a91de0d7cfa2508063dfb7c3ceb0744eacc721eb8e56a93251e117da845f21a0df02a611cc6a0021df196b8b33162e8d70897e25e55b306ffaec9fa38e91acc9429717c7be3443978f080429942288a69fdb659db43299a7f6b9c066944fd0ee208aec0a5938db1705bbbeacc}
\pessHexLine{471d8614e8877d7a28648ed2ad5a35dc7ddb47e3d2bcab3f6f2c76138f5b61f7dbb14d416f48126d9bddf8d0652f513ca9e7fc0e0ee91dac6b7aeb581b0e8998ebb017c597ce1679f796fd6ecb220eb333d49196d90118e97181e42e7192182557156c9ce8638769b374489aee221350848dd75bb7f6deeed1cd0e1a47df3d44b977d3e46eda1c99b49b68332dd366f6b1c6b1f6266a15fa212eee2b049c7ab6}
\pessHexLine{ff67ec473495534970d980436445ebf038d5b5ad63a6356fcee71525f46ecce03820d9590e0c8f8394696ba1d524078e7375c7eaa00d4b9dd85a8994124c4b0552e0b63fb7621ee54cc6d8c1a74658a7945e5040d8097eea57e98b50461f062560c4db3fea7ed06bc049ab5bc9c7bd2060b48011ff04c0cf9716fe03afd3f57ac8d95ae7f4b6885e02dac86b62f117759855f5ea4bd3dfdb149329b27e86525e}
\pessHexLine{1555bb16668f67ea95da52d5f59b5fa8e982b3f3f25bfabd633f294fd0476cc1488dcc85fec5838ad8983cd725fffc6091942255bf1a085329c2a8053c3e5926a8e50bc59adec3111c6d854eaa2b6690c8d607bf40f97e29b88d7343effa215c7ffb37e57d83df76f885b35989e126f6c6aad6c0434d26d32ff82963316eb24659c03fa0b89f9b6c66cef690d6c5714b67be6417f885713eaa9b1aaa9cdeeb55}
\pessHexLine{e0f6bdd4d2b64fedae66438de6bc357487dbf59789166919d84b02d952a1ec2d5a7615b1adbeb98365af6b7483962ed28141993d41b9aed2ba4aa41f0fda6db695b6b75cedee454763fbc9d50ede74e862abedf590a9a331e1776671abdeff210bfe3e7dad385d1c7495cb7a5e62d0b68d6449ef28704bff9d096ec6ece0039caeacf9c755bb733b7d12a1da43eb331f64c7dd5b8fa982a7313c80e94778d20f}
\pessHexLine{b8e18f80264d1f68d5efe9d6ebeea1b5c25940e31821b1b1ee478d6af0b4f8e1a42c9bde26bdafd134a64dd128bbd109c8cdae6ad5d715e2fdd73a9341fb86dfcf32bd981aaa1e04fbb8666b36591f273e6764991c63d7232a8d9a562f3ddff04bb1ff01504b030414000000080000002100162af2d971070000ba1b000029000000757073747265616d2f504553532f436f6d70616374456e756d6572617469}
\pessHexLine{6f6e436f73742e6c65616ecd59cd8edc4410befb298a03924dbccefe44fc6cb211caee46442c24ca4a70580d96c7ee59f760bb9db63d3b2340e280d072428080632e1ce009e00c6f324f4255777bc6f6ccecce6cb2881c66edea7675d557555f577752115509b3acbcea273c049ee64296f0ecf8f4d43b14691e84e523313ecd135e2e9b72c4250bcbc324280a1e06c9a1284acb7aff8c8d7351b01e982f0a9c}
\pessHexLine{c345665977b7de80e3310bab9245106af590b041092cab5226039a0641468342463c0b4ab6158a7c82ef49c20b1ac505c588c989075b772d2b0b5256a01ad632f978ae4d9b24729641819a70dd47fcfc694ea342167ae0309072722824838ecbf02193194b8e441af0ccbc9c96b20acb4a2266052b7d912b9bd360fc9c85472c2f63b8b7bdbddd19fb8005b2ecb3a02c606f5bfdb3ac512079d04f187c91c23e}
\pessHexLine{4cbff9f92bcb8ad8a0e13ad8118e3cc6a553987efb23cd71c0e6b50c9f6390fa5b7c1ecee54a04fb0716001fc0101e008732464f6d09772176f0274f08b40807df54bf2c29989e7c504f963814eb013417458850da30cf672fd6b150db87a6002daf47ec7a790e6fa13d1debd5dc060c340d3df54641a2ecb3ed445c3c0fb2cf8f5f547ca4871daf98a42948c7ccda3f80fe04158571909db3abb4a1aec3d968}
\pessHexLine{61867d18e2c7fd891f06050ae344a07d0a4814fffd2714580520b264026773d56e47974bdfb908cc4f924555c88e9ed09cd92bbef5b4abda465bdbb42240076a2a62680f78f68c2356da7b3b235f0715d68d81902b35070ff1331bdf3d74a13c3946312f4e4a0f132e701c0d975109307df9fb6c7117fce9cb3f483424917202050ad81b98db9a654f2fbf9fd969d4b7ad1c36add4ba94267901671ff1318b9e}
\pessHexLine{07111f7bb964033ef67389f415961a4639487470e661632a6a072a6a3a6e55bf288d4a58378a49e9172c19f87c30f00701d6c31a31adcdd9385be2ebb4238b6ec133edb886bd804032c5a78a58fb13aa5f40fe42964b8067055256ca321a1b8824ba8fc3bcb0904415a146021564a20424719c868301ea259a35facc1a7130c2a0249205d104fa0c09220cc298458a88dbc4f5292f6322de5724b07f7e5dc163}
\pessHexLine{0ad784a19994fb4b3621cf24c6dc90138e5231788cdcd3ac95e1f25a6965a1e1ae06777a3b3a335d7cdc853b46cb1d789ba62e61525b51a90bf71c3d6a6fbbb0e72ce554519588facd81d3b62e0985a13d183a68fdc112426c906695519e2c0be85c84d30ada23b12a8a054ebc2224c64317544448e853585c58b7ba5b0fcb20bc10f2f3db057017a6dffd067bb877a518f577aec7edc660912f06aa8465e765}
\pessHexLine{acc0d288a882c4a575b22a9148d979a017587854351a6159471bd5678dd1caad5b2376222e8ef8392feb0db459bb54a9483f92238ba0bd9fa0b742368a714805b81a71bd533b4611be54a4a76d76bd072a5566adb361cfdbb10c4e6a2b30dfaed341d4210552cbc6f59ed1089b56e6d6abb9649077cecae384a53eeed16eed682dd369be50eb6ebba5a2d8dab8f9d6ead1f0e92f7f5d6331a60bb6b4e504f769}
\pessHexLine{5727f0f4f20798a5b5db8464d7c19ca5bcdd693090ce8b0dd867cdb4b03b096742aa39e80a9766f807798e609f56fd7292330f0361b522d288477ba5d7178e2e46ebd2cbab22a449e65d9c6ceb68c167b03bc34527b5aa27548ea70d0f376f3f613efea9abcaf655fb33bdbc549b1b4daa32447adf7ca2a4682ddad22a40ede242f535b06e2c198acca04d923090914f8b28898a9912a90064455a2588a98f7f}
\pessHexLine{7a805d465cbc7a08a95eb204ed96f89926b9fa3079139edb57648bfd429bcf9cab08add35bac08b8ea3296c79a4adee8f3d22057dd9d37200416c5451639043ca6445bff3c5167fe6f5ecf2627171134d549654b07f62719eaadb9becec946241714984d0cdd3085f7b8cad4ad80477da68f6173db24e436d6e92df36dc33abcce335d6eef75ca0ddfbaee3a6627dea014a52e45795d297629c269244dab28ff}
\pessHexLine{9b72bc3e88ea95965d19d3397abe86ad37430c9b77d851a87708eee300cb296304612e2e50e6838d871ad5c638b3cfd37a2a798153e98fe4e771b9507871dee688c55c0a372489b57269677b31993a96b553e882de3b09ae345afafcbb88a58adac52203f22c4caa9bf579314d9d5e7e8d871b1d1c3ce7909866c446c0cd91684c74d925ca7d50ef8fc418255dd60c45cef148d9e902c7e66e81fa1ebd75d5d6}
\pessHexLine{aa7d893ec1cec5ad3b32cc64294c43364b256c278cd76891a913f405ed1ecffb23f391b9c1189b3ba007eac682a0cc674d5e303bafd3ea6b6e4550153c3b4735d4872df458c6bc1b3459af21267637253a0811b1afc26fa366ecacb390db50dbab6f38cd65eeede5a729d1a7fa06d65e723a59c08816aee7b73378fe56b701a8fc4bc890a328416d7a7029d4242d90a6300a2e4c88bccd5d10a57e45305e1985}
\pessHexLine{c6e4d1759327f5fd9a5eaff2765c18793b8e0b95ba9218a9df9dd6258341fd9613906e4a37c0bd71e4ee6645d35fa152d4382d543ba4b6d6f144856055ea4e0897d583bbce9c83f595a18007f71fb62fec3a66b99d42768db76a5bd4a9d01050787acb82b0e931e27f1102bdb1ed9a8b8fbdd5d85d015b2de8a9d9e66e62119ff016f7ad5bc6a7b5f12fd9e23b49d0d261d5973816cba22bff53eb5f504b0304}
\pessHexLine{1400000008000000210096c3cf7975060000d115000029000000757073747265616d2f504553532f436f6d70616374457865637574696f6e426f756e64732e6c65616ec558cd8edb3610beeb29a6a75aeb5d25717e1a6cbb45eb4d821ef207bb45802c36062dd1161d49d492f4da4e5ba087a268af057aecadefd07b1f659fa4c32125cb5edbeb06099a00114571febef966384e2e9369c683a09c0e331183c8}
\pessHexLine{4ba90cbc7cdcef47a7322f596cfa9ca9387d3ce7f1d4085904fe08cb3278c64c9a8961d4655ac4518fb3cc2d83e0ab333e2fa5e6e7e0156b1e937470ebe813e8b39c1fa5421ba9163093ea2db022814c5cf2238d26390ce5b448348ca4c2a5492176aea016eb0bd7111cdd0a8202d5b8f34d7f6b4fbba4240864c90bd0313e12e88af18b922b8696b5fb70ca945a9c4ac5c1cb77e5bc5f66c2c0235e68de1585}
\pessHexLine{5b7c9d8da51226cd9fb219ac63e2346dc4abda7e2555f252f144c4ccf01ed772aa62aee19bc5508964a929b8644ab061c6e1fb1c2ee018ae7efee347387bce5f7325e1e27cf9bd95e0d727e85e0e57bffc6ecf85d0622b7baf9fc9042e703bb567af7efd69720877e0eab7bf208149d850252a317bd619b52bbbbc0d5f401aa207b2e0796916d0ea89716a5083c0fda63f861ec7d0477af0e491a08433b58830}
\pessHexLine{ec9261e8d07a2a678fc45818edc5432ba5c6dca0987716d32a0b9befa9d397f01151a41f33d28eaec1f1490090a15417977031e56ad117efd0850b7a0f9d76200578b203076044fc969bae35bd1200b4e9f37366907d2e753d3eca1c5ba3e1a6f3f7ad4017daa819b609aa7af9f892171b95dceb3c7c488adec05ddcb873fb9e7d0b021b30f205b59eb2b20e18723647b0b64411a22f2d3ab1c51fa7708320b4}
\pessHexLine{ee763e7b601dd90da3f512cd90778ac74866dd74cfa3ec381025ccb0485b55d7b7a24c8e3b16758bc21dfbcfba8ccb488e3d49894b2c163029c7facc8906034645c81109540d43d0a02011a3119429d31c7d63d838269619c4624a522bd5f8aa89f99d071666cb6e857baab9e7cfdaa89c32fb6d3551248726ac2859b2477cea4238761a4c7bd8d636325a4d0e5ad6bf36a90c695be1268987569e84506cd246}
\pessHexLine{3810b0ce8169770e86edfb9d836e9b449d0f07dd3777db68ebc05a3a81e102055376c921fd1adda9a474dbc7d4d0e28e83ccf998d542a728b474acbd0c67a3c93515588c31f93d8093a5c768dbc6b71271db07eae49528c65ece9a5a89b529ba29628f13323c624932c8f8001f36784bfa289f6676cb3d460629909e860d53831a33fbc74150507fb35f27ebc093c356ef3becbba811062b92712db915ad4dc2}
\pessHexLine{45260a2230c8225bc0595a1ca2aef320a8284e4538a02bb1c5e771364db8e5da8b92ae92f5d29d54adda138fa4bfd36c8c6d1358a3787d93ad354ec2886c500e3cef964d7663fd57e8d9b61bdbb7d6a68b2d8a65b2d9b8f3b021e37a5454f9d463c55b7f2dd47e8621e9ab29abad5dbb33d08697da22bb31ceff6aa636a028b06fad2e17961c2b9647f63a12482e32d2a34289c3c8285668740aa5f9dc4e27eb}
\pessHexLine{fd6970ed2f4690aa1524dcfd5fcf035141fddb5d1a031a8376a732dca96de9f07ebad678e886ab8f4cc4be3542b35ad50897b7df2626a2b9c605b4f2a1e2682c0b6dd434c6290fdffef9dbe7072f486a11784fe2438d32ba3357b72a1fb600babc47f7023474e6e394150805dd90ef5135ef5f3951cc4a3345333d87981f5a60db9deb3a259d513338db39ba9281814fc5b99341fc6a0ab9599d7a1965770f1e}
\pessHexLine{79f63849c2237561a5db008e5e55eaabc4796962cfcacc757387f314c6c79f4b2eb1b2c44e5d0fe8512ee63c594685274461703477a319c8a9c16ec1ab9e30c86532889936be265c6bdf5d134e5374c932df631c2a6b979ca2d80688562a670d193b55511ab7e1305232afce0bfdd484e1b59ced5bf7ef91af8f50ed9b334431dc909d9536b76f529668954ca806bf3d1a767707169b286b6bef03d3d6dd6723}
\pessHexLine{f7b34f6ec9e0619d8391e1ea8950daeccaa2bceefb4728b82a6592d6583bf82b59c20c6f55daf801f0f72187932f6b0ffcf13ab5ee8f1679e9a7ac6574870d9a3023f343a04b2aa25fb6d58bf5fab01e33ed08e7de6c19d3eb796da4945a207b855978df34ba0073f4ce13ec5a13dc016fcb092fa791f4530bcad2e3a12892663fbdb9ee2c547e42d82bc5a19d529a45bd9fe76406d91638d899c7dd5642033a}
\pessHexLine{ec5a8d37c4b6f12647b83c043393ee98451e17e730d5f88bc142b15676ae668ff728b7b58ef3e1fb0da5a56a37f5b0b1d24a6fc0cec9ed47fb55ba7feead3568ec4d5689dccac91b3dabf95823ef3ef4a6c5f5ae577ffa3f5b1f6a5debc9db9dd914554daafda2f980ccaa3cbf292941c031aa5dffddf92f504b03041400000008000000210042d9e1a0870500009b12000025000000757073747265616d2f50}
\pessHexLine{4553532f436f6d7061637448796272696450686173652e6c65616ecd58cd6e1c4510beef5314b719693d76cccd604462c70a2209c60e04d932a3dee9da9d4e66bac7dd3dfb6384c40121b822218eb97080e7e04dfc245477cfceeedae34de238802d7bc7ddd5d5555f7df5332e15af0becf5aa7a50880c4459296de1f0e1f171b2a7ca8a65f6b9d2fc1899cef22ea1676c50a01339cc99213d9f9ee2b45206cf}
\pessHexLine{a011369859a164afb7b9f101dccf6ccd0ac80a6412f2d9400b0e195d535bdc3cd9ac65f30c43a5c1e6e8f7c804a818e7c8378c37034aa65fa24e6063b3d793ac444332b862f323afba31495528618f693ddb531aa11179a0a6c755212c2cb979a8918b8c590c67beac99b47579bf24b9a15b273fe68b7bce853da1b39a54b420349be17800ede114b33a2060d0a6aaf25a4a363dc26c1f2b9bc3875b5b5b57f6}
\pessHexLine{1ed1513b40660d6c6ff9af5e6fccb470f7c077259cc30e5cfef8dbf770fa144f502b383f5bec479c760f042982cb9f7e757231446c65ede489e2704ecb62be4ccf79501a2f349d3e5512cbcace203a12a3dc02070179bc7c97f51f3b704c8c40be2f7cb0999e258465c5084f881eabc9be1809f2251c8fdd293d424bc71a437a3d8e43186a0a2644174e9dc7ee0133c2acde1dc34e0fe8eb20c82e05efb9e036}
\pessHexLine{4f26ee374404d0ae73d01f026f64c2996589111718c336dc83af24456e6797b4454212ebccadb55d24f79231d1fa22d9769f7d88b6e8278ec92d223171ae04cde4cb74e8307833f7e62a3f2653bf855bd9e5f60633d2c6aaaa985dd731378924723646c82fdc0977b1308f6d6269dfa42ec421ebf64589d25070d381aa2527bbbf71f22bc693ff544b000c5508064ad2b5a79fa39658ecab92099970c703cabc}
\pessHexLine{34639a9f416d841cd1c50b9c2c1bbd1d4cdb7706530061e2feee5694168eb5af51d72aaac8fe68bb4929326e1b2e7ff9e39dccf41e3f6536a9d4840293ba0fed41890633e098094e6474cfaac4118b491ea7ae7a3a9456639a570bc87dd6a542be70857aec72f9800ab14be3e4b376316a72b3c3c6b84550484ba5680a33c8173868b79d2939d2f7f588f4d4125c68ef287f773ff1a844445b9f63473812c6a2}
\pessHexLine{8e13ab08aa78d912fbaf59422cee36c4254693171ed03e84d2d35f31be0f4f98d5629a90b126257ea71754e3fbf040d8af310b0a5335a4dffd9613a5e2299ed36a5a101f96ca4d87fd308d6f7970169f01b314d4b5be2cb97fdd15ea2837f8e74deaf0b1c3cc4599783bf7d69f9b7b67dbcc39d48a2738a593d424fd43aee3a53f6cd3b90c169428aed9e1342b6a9a5588585f8476deddbea8e74699e248eb6c}
\pessHexLine{c984a63146d766af64aef88822d4745298af51e555b585bf7ff7ba1bedb72474e888776a9b4653170d572f5ffd49cd916a94cfc977abb51f854277f9ea2f0a8354cdf4e86d7541a9dcf8f7fa8884b41dbb766369f483e8e6ae13bf89504070752e4e0a35a201b20813a9bff02e0176ba82d696889d9adb23ebebf9d80deb1bf02c27df98ef04404f342ba36605e5bb9bccc7a86926a68b9a295e4863751d840d}
\pessHexLine{9ed728692467da8d0a54241024f37de4c44fedf3d6e32394664a6b329a065017a3cb9f7f80177daaaaae5d7278e1065337996e5193cfe3bb0ea7970e44598b188c61b7492e2f7d50886aaefa0885e4384ddc6bc973e152ac09a0bfcc85cccf5acdad8d16e80a33f75352fb16d29a94df14478a55db7df5044ebd6dfd75e46bd14efd7774b5fb7733c237cb947a1ce86141f33f4096334909ba04c675775c3e8a}
\pessHexLine{02f91302e67584247c216dbc58af89caf98dc01083e62acf0289fd7bda86a907e1259198c988c833608551a0d112de0690d83c03a36a9d117a13a55ff681117143e18289d0d8c15bf46f7668fe3be216e472e5e2f57eaa8953ef6bf4153e05a0e8e67555c46bb87230245af516650acb01f28007d59cb84dc295f5e87f96928b8998b7435243ed2e401644ba9b9c5cc2265dc1e61d33347e0f298a946537fde3}
\pessHexLine{e61f504b030414000000080000002100cab5945b890200000109000029000000757073747265616d2f504553532f436f6d706163744879627269645265736f75726365732e6c65616ed555cd6e133110beef530cb72c6ab7d016a82a21417f100768ab0409a955899cf5346bd56b3b5e6fda057143485c917803de813b8fd22761bc9b661d290d7be0404f59d933df37df37334eae7929318a4c39922205911b}
\pessHexLine{6d1d9c1c0e06c9bece0d4bddeb6a64051f20b369b622ecbdb6fcc422172973d8c7429736c56259c23b3692588767ac0842a31767786d7481e730cb2a307542ab28da587f002f5357320929d14974587f102f64757d603c18e014955b038b8caf01531c52894cad5f697b4909a572688b04d637a248b11c0b02c02562839ab44105fbccda6a5f5b8459d89ebe1e18291cac161f4d99155e2d7cca6102bb70f3e5}
\pessHexLine{c767383bc253b41a26e7ed7d8fd3ed2ba120879bafdf7d5c0c3db67076fa567398d0b1b83da6efac018d5ba4b323ad3037ae825e5f8c33071c046471c8e5ea9f5d18504b901f88da6466ab8424184632a0f7465f1d88b170c52c3df659768c8ed266850480789dca92a3d7706c3cd822774c6e6be5fb5536d41c2f403127a678e8fb55342260f739dc311b49181d01f496f99ea49a1336304f0a0dd3ace830be}
\pessHexLine{99e4e4b6e63e53973395707b16c7355640d4cc455d5452a0a4b924b54ba9e61851e465d6777d1ac70e22dbd87b259172a9377ba24b1fdbd87b23d165489b9f2f0cec70446f891ff785295e890437df7e5229004f36b7377776e0214c4ab4d5407ca4059a78cf68b77990ff01b6fce9a8a22c668cac3a2dc7d06859299d0b2629eff72fe2f78fe49c8bee8b90260cf26e0d2d8e45e19fc9a1bca30dc326a75417}
\pessHexLine{5af216b916a7731cb31073e503992cf1f40eca791bda25993721d8b16e2d78fc68fbeffe77f33e2867c1f9c05172d3ac72732ead5d8eb9b460b7ba49dbda7cf6f49f0e5750d47f365addcc45f271d53ffc1f504b030414000000080000002100d1b388f50c050000c40f000026000000757073747265616d2f504553532f436f6d706163744879627269645365617263682e6c65616ead57cd6edb4610bef329}
\pessHexLine{a637b2a069bb47250e1adb097a8813c73260208640acc891b836c9a5974b4b445ba08720708f2d50f4d45bdfa46fa227e9ecf24f3f942db78100f167b933dfcef7cdec6c22c22246cbca8a71cc03e04926a482f337c3a17722928c05ea87722c79781eb11cfbbeba64e318af840c87c8641059d6f7d738cf448e23a8bfce31505ca496b5bff70dbc2de21882ca32ccb84a31cf41142a2b14c46c0645ced329a8}
\pessHexLine{0801e718140a43880c00c824863c600a21d3583cd8dbb7ac942598932dec81dc001219a690077409e1984f3f6428991232af064e9894e5899008f5e463311f663157f0b160a92a92d7093d4db4675a045446df186cfaf914d31c8f797df33a9e0ac95594bc63b3ca7c6da4b63d64640ca565dd33c975e0e0c704ee60008bcf7ffc0cd7eff1134a0177a36edc0e69f42dd94f60f1e577fd9d03365b79f7e94c84}
\pessHexLine{7047af79f39aeea3caa8bed3b707f01222a7337bfd5ea49864aa04fb824f23052170fa60d9b13297010c896a0c4fb92191c9d23b9798312203ec776276caa75ce5f57447cf92535434ad4645148954f35d54f6429c40c032e2e20a8d631be7415c84a8d7f92133315d814436e734b4fcca2ced2f181c59007cd2f0d669d00b45c2787ade0a2604a6270285a24251a36c5dcfb5e2523207602f1e7e831b583c3c}
\pessHexLine{e858e6a83cc9d229c52337b64f58b686cf35d3c0c08871eea54226c33bb0d712c393457a45d2007b33af3ca3e816662f46076e6a4784b13279813c0dc9a3f95fb16d005eb0f45683bf6dc23677e1c0a180eec396b590038c09c88165513c28279215ae7c89134e094b9ad26c2d1e7e811b170e61f1ebdf64e0c6f96f5c9a55ad486207ba8e9682becafd732d0d8e605c92b588dd234412ec9b267306b58faf4f}
\pessHexLine{640b9f4c4191f289968c28249531bb6745f486c7189e3179fbb4e9663d647c06d75bb0fb78073efdb62ec10f849454b7fbfd11fd14d1d6eba875f73878ed751b2364b2b1a7cde5b4c58048e312ae9709759f20dc2506477d2527635c3605670ee523056527fd900324ed7cbbdbd7762e12fadc81b2cbab0ed0d359d507d8847c6955db7cebb98ddad6f62e6f39281352a282a35760d3925441a5f30203718f94}
\pessHexLine{10b9d90d3b074e5b87ce74f3c0a4de3183087523417c87b88a40391ecf87140107942cd0206a44aa35d3a170fbabcd76c9b81bb56387495a5e38d7edc7a6967a587944b0734d68bfd668ffdfcae700cc684f81847ffe84d57a398b5022019e5534091db984a920a25bea9e2213809f2a3d127987b0077affa24aaf2fa5bba3446a33954e4b6d699779a577a8ffbe6bf1f98423c56905b3ae42015593bc176d2b}
\pessHexLine{a3a5647f1601a3d642c5675e8c6b045e92c96697ecd3bb9f17891fa3af81501d7436d6ffd5b13d82a50e9a5ffdba6012c62a8e264da8195165869e462e8c745c587e974911fafa69f40224f5d0aba58614f7649d19b4ca7d44f3474dca553542033d6ff4be5128762b108d56288d29ccab7df425a3e5d1b980b60e5f4c7c3a59d0a6a4dbbe5451a33ca1bb229d8838d429e5b5a395a5ba7dd3c109443a952027}
\pessHexLine{713b554024ac4e9d2f5fbc5aa79a2cbabd0b75e1994ae8a911d5e833aa84e9b3298e344845a27ba21a61b6ad8465e6fba729acc46e0abed0992ebc313590d58b2af7d77600bdecedbbc04e14b7a5c271f43170af6e96a935d7673ecadb5c71551da8a81732c73f4a9a82c5ede1cff4558c5a1d02546e1c200316c7e640d868be8def0eaaefb8d859f7971d7dff53f43ab55b00ee7aaeea2aa2556b2131b4f584}
\pessHexLine{fb2f504b030414000000080000002100faef608d52070000431800002b000000757073747265616d2f504553532f436f6d706163744d65617375726564457865637574696f6e2e6c65616ebd58cd6edb4610bef329a6e84594142652922270e2a09193a2873875ad00016238ca8a5c8bac492ebd242da93f400f45d15e0b143d15b9f4d03e47dfc44fd299dde59f44c9b28b3609228a9c19ce7cf3cdcf2a125e}
\pessHexLine{1e72cb4af26918b810448990191cbd188f9d031125cccd5e2cb89b67818847228fbdb4553264691ab82c342a4722cd12295c9eb68a7fbe9ccac02b95ca1758468885211cb2cc0f83a9336228e31c7316ea4bcbfaf4842f1291f25330a653ee2a6debee9d8fac8fc1f880b799747d9807990f2eba9e710f22ced25c72ef8e64f13978dc155e10cf80c51ec9c5e82f48bc79c9e5d2b25efbbc3032c557a790a73c}
\pessHexLine{85f7c6fe7130f3b36334e390adf70ec0b3d23caa452cced0b7904d7968653e97fc4c48b497274918a099cc67198441c6250b210a16ca272f5840107b7c019940090e6e8191f6954bc71a098c477ff320cb93108d31b48ce23124284eb7b5367a99a3ea3488995c4228c4799ea8585d9fbbe7dcb328d6881e137e20056621e67d0d5990a19392b9e884cfe40cada208594d59c4c10fd24cc8a563ddb96b5931de}
\pessHexLine{491312adf3e6d08051a5d71209fa78c0a45c1e10184670241663042583e73c4ef92888f5c5b37026247a12bd6473d094a94c694b15ed84f4280cc4c2187d83778ef0edf838e3c73c15b9443a5ad62593019b861cbe89e002f6e0ea875fbf839357fc2d97022e4eabe71d0f9f7e86ce4470f5e32f2467438735eebd3d141e5ce06d9f64af7efafeab3e0ce0eae73fc083afec9aa9a0502359fd52baa2cb7bf004}
\pessHexLine{7c1b3d10318f926c091d452cb410e0fdba3f99fad883319608f79e078af4985807c34c18b1aef352cc9f0733ca9c56b7490b7397a19a71d6b23c7e66f85364083a1205eaefa5af79dcf405f6f62d80108d15ecdbdb873c5695d491ba1a88c046bad35a27fa2948dbb964219abbfaf027fe3306e95e8efc9b2ef109fd91733871b599897ed3c41512599bf5e1c5451e5c3ae9328a260c6b6aa9ff3f359a7c412d}
\pessHexLine{403ad885122eb3e5d587bffa85df8ea235deb1a8309188d10a1e13e5472b2a9d15e4eae1a0ca3e48424505a0fc81713ecd960977f822b30ab73aed311963139b1c8c53e84c970a810d91da1bdd77b1fdb679afb0d91881d222f20eee753b516f60bf1bea94a3bb457929d3934484cb584401f69696c44bc282a2186aae25d530408fbe4854afa9330bfefeade928d596a25f21ac488d6d020550b6fa66dbe8de}
\pessHexLine{b71063edc0fe5322135df6e1c49963e7e0a79463124805b62c99a28ca107b15865aa1d8cd419d404d36d82c39a20f64f12dd320d1d335d8e5820d106535674619b42958649a9fe34d63132345ed487d40c865e0fc5ca4b125867760dfd82d662b7349484a927b0d56751d15f38384eb0a19c61faea807f99e33ccc2383c8984538b7a4e3b22423388f6ba87452350b8a17f9be6d4c001cd2aec224cd0b9c60b4}
\pessHexLine{b7389494150031792a317659892ea3c12de0c9e3a790e28e81930c2bf3a41657df00a2bc9f6812d5ef1081faca8fb64ed1df35e5b54a2fa23b5d2b920396e81141fe0fab5aecc1e0a1f9d6d5c3c0f158c69c34f89a3ba1980df1416fd09e79dd11fe8bc4975d632502af26bd9a07da2f1a85ab92d2cc07d6bfb2dd5f317cda5ed03ebbc4a5a4a5a475e86b75ade5d36be5870df9e406e55d185a87ade4736763}
\pessHexLine{f7290a6aa3c4d06ef4874dac6e625747f5252e704ec8e359e6d33ce1b1770ab891768d41c477c65ab9847626219fcc853c1f2308b4916c493d3243596c3f4b389595ce05618bcb541b71a8b98ed4f31c37f33112be55de2af284b266116b6ae1e44ab76b46a8891556e9e20ccee333117af8b5b4f3d8e05368c5a8d55e91373414d1c885572c7312312798f5c759469e0d2bb1b8108bf290c4f08324fcd8aa51}
\pessHexLine{1546d835d4fbdfdd6f31ab263761457b06f22cf0b85da98bb4c2b052c77a35ea30c1bffe08154c542b24b82ee1d40e7c16cf78adc5f576697025a586dd629aa8335af92607cf5de73c1bd11adc58607b86dbc32e86125c72ad77cccf427d80c456bfa6f270d81d157a1bb46479f9e292c72d161e0c1f3dea2288bdc1bd075d422c0ee944464d50f57e6a1ad26bf6fd0df0d5446beced0d3ed1b0e1514cc4b45c}
\pessHexLine{e6ba7ec8baee39b44eed41696e97d5ca2c7f1b404e8a0dc6f7cc246bf438db315cc053e64eb3c486d5949751d516dd3298096e3b09ad5bc5098702dce68e91dfb7aedf465e2b153a75aeef22bbed2045dfa2edbd74af0f35f40a704c1c7dd802b391a1c9d7dee7cd62575f2af0dd67611b6e54808a4cbb43f7a650d199ecdcefae7aa97f25215636b85f0c935b367f7d4ca68fdfab5dae3688dbe09c377dbd25}
\pessHexLine{79ff3d651bda2be56ac3a4e1dd2a2e2ae7559e6ee2e7e6a5c32e4fa4150ce53b26918805f5f3c4aaad46a6fdef986cdd2ea06d4cb40d189732b86dadd83ea671dead4d403dd1b642bbddbc8d6117877484047741466b73ea631cc39b91fe56efefedb04801ec5e7eb7ab3bf3eb4b39a45adbaffeb96fe7163226f1f5ba5cf50c6fe1845581b4a6a7d33eff76ee0ecaebffa53328da6f1e68d796bfc677bb23ab}
\pessHexLine{e5ac74aa52c6ad794243a0dcd06ae05dbb5e58e511004f06d7fcacfb0f504b0304140000000800000021008b696f5bf2030000df0b000027000000757073747265616d2f504553532f436f6d7061637450726570726f63657373696e672e6c65616eb556cd6ee33610bef329a6e8a192e36863f7b040da14ed265ba0d81f0470d1021bb8062d4d2c3614a990546ca3d8dba240af058abec0be49df244fd22125}
\pessHexLine{cb726c677dc8e6128b9af966e69b6f462c74564964acaca652a4208a521b07972f47a3e45c17254fdd4b551568b8135a9d6beb765a4a6ead48b96c5c2ec9ae343a456b770357ca617621520fcacd32e0b2efaf70516a8b63687c2c0603c69e1d7fc1be8473ad52830ea1f0397303691dedd8f1a944280d96bcce93b19f730489d70e5c554ab4c00d4286a9ce30836ba30b70398a16010c5737360178c1255729}
\pessHexLine{d950c533044b29335c605a39c2209736f41cc52ca71a8e6d5580d195130a813bc03b344bb8c1650d6d84d5ea1befc978f63b4f5139b02957c05516f0b8317c0973235c93649a738a9cc17419de5b5ed09956d6992a9091b0e3678c293ab694396e74ea9218a859176ac6982e51c13945207e09b9317aa117a3520a079da6699309c57d0aafd02894a310ad32a48b3baa21d0fb4701b7700af71ffe790f576ff1}
\pessHexLine{1d1a0db763c632bcf6f5fe2a5ceedb085146563f0a0505dcfff9b7b78f21e21b67efdee80c6ee958ac8ee9775e83c70ce82f5ad0d36b3dbf1033e12c6420208f83c147f8ef5f6f07a7676429917a473fe11105264dcf7ee1b222c26191dc7149be91f13f2aec834952328f1923c689a9c2d733a19e96d5539593fbc713f8d657b1a7b6dab0cb6446c9d23b58c4c900cee04d5d86ef5f9aa39fdac4eb19a2c886}
\pessHexLine{7eaeccf33c4ebcf45f910817b12767ba24704b13085ac9255c7582f40f666e529315d2dc934a1f4226e34d22d3cfae8a7dac0d89b5e7bde2e8eb5a2c07571a325e092508bcde2df864226fda3da2fdd2dd83c9651d278368abcc87b2a75562044dac17ffce459d60f38c1d6e08aaf12f57a102c08e859c6c15bd83e678954732f023b5024d06fdf6c5f0a83d1d7666ac39fc7c7376daa6b395b49fa7e0d030d7}
\pessHexLine{e9404bcbf654ed9f403f6e3f292a632dcaeda97b904cff71d627b6c4b4df4d726f7b1b0afbddb5b54ebbff4891e3ed76a44f28effdfc0fe1feaf8fc106607872d28b8aa341fcdbb01745a5f45f3562b1e7d7989e0de9456fe3b4e536e77708f48d3c6002eab256f2af1ded27953fd1f435cf91677ba41f85e5d248efba52b080b3ef82ed2a5ebb8a24c63b64d2e632f5b95ca0b2f8839c69ba0de4c59e94e6da}
\pessHexLine{dc3c08b6f383d164f548c8af7cccb7dc254525271227f53fba3245d487ba32e29e0cd78c0597dc268eee4bd643d02b3387ab7514425033978ffd5d88ec5bd794943168fb7cb411a2f7dcaba1ab83bac5a024dd4a3c192d0c09c20305fb5d52691c758133be56c8fe4a071de975e1e210aa4570da71b903c4f84b207d800f502d21a69fdc0707cdf99860d6cc30a49be4fe4be0ff504b03041400000008000000}
\pessHexLine{21007a91d967ff0600001716000023000000757073747265616d2f504553532f436f6d70616374526967687452616e6b2e6c65616ee558db6edb46107de7574c5104a002596efae8c4417d0b50d4a953cb408c1882b022c7d23a24975a2e6da9699e5a04ee532f40d1a7bef54ffa27fe92ceec2e2fbab8b583a00f6902c81239bb3b73e6cc99215315970906415e8e1219814c73a50dbc38e8f77b7b2acd4564}
\pessHexLine{76d5ac9f27d2ac33f9a6149929536fd917699ea05e67d847a1a3c931ca2cc659107c7186b35c1538006f5b6064a4ca826073e393e0533898d189913410b99d41cbf1c46cc42a1532a38b4ac73213060b10590c6682d630418370254d86450189b80a8213ba53d8a341e358160635c802628c548c318ce690ca19c61b5ac47206d352198999b19b6ae4b362d43d802f4d11442253998c4402e73293741066658a}
\pessHexLine{5ab0dbbc6759d0862a4be66014e45a5d92c5b41404dc9c7d9ab09741aef152aab2202b918964fe2dad2147e988834bd47388449ed3a573a90be705e1a2ec1f8ea10b328b9292421f071c33cef8576def23efc24414169342a408aa34796920a6e0b51c95ec6e2fd8d80c828cee16042e2e64fb98813e16d9eb2050396650448a3dda95e3a39ca355ba7037f684d6f33da511be429d61b2ef72e37ef48d2e2353}
\pessHexLine{d2cd2512c13e6605ee92a1fdb2938c952670d243ca96dd762da3c0d1e76086910da0b2daa1bbf29c92e2b87329b414a304e14d0a5b70f3c36f6f994f1bc02c90bc514ac9a5603485e788c02891571458b2c004ca9cbc14096611f680c08af1dcae8230a69d9f91fb29dcbcfb95cfe84028ab6bf47de24eeec05600f4cfc209314898c0cd8fdf5bb3903ecc3cc75e24740c61cba443cbb6695df89c7d3966577a}
\pessHexLine{7cec01bb03a176b96107bd79cfd0edc29e14122df75436d610da7cb6b3d28be558720e86eec8351b15f334ed38b88e32ac2ba429b52e319c8807e64a01fd2e09b20daa801101296c0ad1501dabdc974451e366cfbe0b70ba822ebc68aedb4b0e150d9b90274cd8d500e0021ec0f255b808b84e88a3a9cdde90831cded91fe78d0357fb3bff94bb25c7ddc2d0d2c659589041777a442d7278db43e37cd5feead6}
\pessHexLine{36c912ad8d26221b73a8f6fa268437d73fc16bbfff055fecae06ccee916b85393c201b591c9a1e95c36bf6ed81f56715227263c8e05ec1598b752454e77236241d8ba990076c709e34685ac787f7ab8806c8366a6b306ba3d282af0ddc3258ecfdcdbb9f97b3dc055b3916f721496b32779f8320f00da7ee344e615a12724a6e9d50a61fbe85339f74381dc0d9d72ac33427513f1db872d9a91a4299c973a553}
\pessHexLine{16122b7deadcea0bc918b501527cedba9fd56b961aab3bd6095dfa7aa116c38dac34d607ae1ed7115ea2852c4472eaf41621396502e6ce8012b1ab54e231a73dead29ab1812bab3fbcd8dc5cff4250de5c5ff3a6051a961c621eadeac242dfeeb95ee29c79c93d0d21a7a5b30ef193cc1b7eb4bd1e3295a8317d50ef1760612fd86a46cc70378e5a8ed6372bb214d40b5ca73e6b6ff36fc1567174ad5bcef644}
\pessHexLine{931c2d58eed03eab3e700151591208130e86bd79f2f8a9f3e46c42387be48b92997b49cc5a65422ea46e417fb68f918cf9eec194b968b1ba2fc28ce87c85114be08676bc78a131e64ecb605377475aeba6923d0297d6cfe0a1f56179b19b609657336716d7cf1bf62c465af3e783476c775882156d72e6c4a4e646ed33af5c25d1e20eddb5e4efb6b6eb825aa0468034e12de9504b88a67e9621e9c157a8154c}
\pessHexLine{d7d2c32afb0b3a8446a9f5a22c16aebd7aae6298fa1a5b3bc18413fefa193c61996e746fa1e9f92cf0b040b66e4f7fe49fb483736f0bfaf42080f1beb49a2bf4bc477cc8057102c24375b5cf5a5d546dd4ed68841ea3a9f7647edac08e72ab986d27e0afdf617188ba9aa046dae7caa54f71d65261e82940d959dc1ef11d108808db4fe1116c008ba0eeda3f0bc9b2a4683771bbd60d5c650686d7b344b1e2c7}
\pessHexLine{c7c4759ae389d976d68d4158ff26849f45c8c1e143331d6ad07d9552256928bc4b05fd065df0aeffb50f45ef117f7c5ee336247c321c3bf82ce92b115b8762edd3ad9551d5c2a036c5193fdb15e5c81fd54b7372bc5935643d4c70c8270c61d85901e9fd0f6d1de2c31cbaff4df874b88bdc8e1795b2b04bca92d0aa767d8d47a521ff1a3ca65aa427347ad8a3670852bc4ad6e8416f8833036f76d68c163b03}
\pessHexLine{96aaa9a7f98eaf8209174fdef33cde86a9ffdab14d649bedab71d12626afbf4d9b8e83cbd35b5b2a9aeefc114a4633f256c2d894c39a6ad8f61ca94b694152ef524f553626821eff6df2c23b1fdfa9d3ecdd08dfdb8f7aaba6704928987b6aa18aeb19c4554edbd5ee5a14ba707b75b9baaa48ceb544ccb313f2b33249ea3739fe7d04d9550f94f64d867fdfd37a94f44fe93452c3489100ba69016f1b945de4}
\pessHexLine{ff8fe6b7ef1fe76915f5bee657f5fe2015b9b5bf3bf782ba9b28ee26aa37a221d85d680bed5293e1adef56187577a1106b1daa53f6518b508b99f7529f9386d0f7911eee55f589ddb55a5f3fcef3e0b9fee5dfdf504b0304140000000800000021001ec3b261a30700000719000029000000757073747265616d2f504553532f436f6d70616374536561726368457865637574696f6e2e6c65616eb558cb6e23}
\pessHexLine{c715ddf757dc200b9336a79d994516b265644623c303d8338aa4c0820581287517c996bbbb5a55dd1269c7401681616f1304597a9345f21df9137d49ceadaa7e914d8a3319db808664ddc7b9ef5b95a9b84a651014d5759a44946485d2259d1c9f9d855facae75129fc9db4ae66522d2219a239515222a1de9a934aad291344394ad9c1391e82fc57d10fce1522e0b65e415797a23a3325179107cfce437c16f}
\pessHexLine{c90ba7fba4cca53138163a5a48c33f2c08279548a94ca26f656948e431080aa14529497b2414a92a2fa53641702ca2052d12532abdc2cf792992dc50b990e04aa157c624b2224d6649241884176ce5321544566999e4f32093c2545a66b026a4732b00f2620f8f12437229a38a25aa3c5d9198010109325504df985995d22cd1a60c1cc3c4aa90cb28ad62d896c016af21262df26f9d8e025f19999c500e7c77}
\pessHexLine{92e26436ab0c904e823b9126b1435d6835d722b33267c952c64f4a719d327c11c3495a5a638037d2128e4284526b89e53661c0ba66490ec7d65ecf44410be180a9fb9ca254180328296446ea4ec29d5a82c5392478f27110e4229306a193bd2439b3e61e5bdfd828ab42e66422fc13d38b64fea690089e42b0ecc191d07a75a480d8f3bf50cb3304a8a4973237f24592bb0fcfd3b9d248880c39457fac445e56}
\pessHexLine{d9f36e249db835edb5d0af958e4f6adfb6096c595c567700df099d586f7e9fd12d1dd0c35ffff1035dbe96df48ade8f6aa3d1fc538fd1c08337af8f16f4c37a691e8fdf6cd572aa65bfcbc60da879ffe7233a1a7f4f0f3bf28a69b71475452b331ad53ca9ff8e3efe8535a8c8140c1fb45b9a2d169325f949090e0f72e1e97040774867a94f1cbc4d699d0ab10b6a3661080d197eafe6532e7283bf63173e939}
\pessHexLine{4ae0a0061b04b19cf9c278c194a30b1c9eaf0af921500064898f7471e550d2c121bd166598aaf9331a3dfd3d7d4823fe6e6ed113469e3a8c848ee9624c1fd1d33114e4c84c44a672805b751cdceddaec293b69e46aea08397b010b0e0e03a25496af40e3c3d4a360880fbffcfb7a45553e53695dc37ce833e978c935dbe44088e2abb4485f959cabf801a49f109a58829a4ccad5c32fff81c6139d64f20b6116}
\pessHexLine{61952733a56d6a4e8300a5877cce5a93a633f4c2dd9e8438eaf8e0820e7d2a9f6b1458580bb01ee844c6d976bd02bbbea7cb2d2c538fef8ac966e990fb5371ff1ce1f2fd8973f54d610ba8976b48969b3a377d3886c96c44ce593a579e83153aaf5baede403941df9161c17f2140b00872c87c66d6a8c6d64b35b3d578caad93fba757dd9c76f4c62ac31468cabfd1b1d84bcd06c669a4347a62398c15750eb9}
\pessHexLine{8d28ba69f3c1fa782a6fdfcecd168c0b0f2b5cc43bb1d30d1d5a0eeae54fe37a0ef27bf010d4ec0e319b39adff1f4a38ac097af52723e6f22db3cef1d4258f1917f3b79e558d21a13d1d8a532fc41d036a289c57be45b6568fad3cb07edf8ec7378561f5dd6ed9c58e86f7da0e7227ff54ce52b7fd84d743b42c3f34a52c8c05e87680e33b8cdcf7a8c5e7c78defd4436cbaf9e8950f8b201ade0cc31ef03d6a}
\pessHexLine{da1e9ddae58563d9a4d589db73424e9e2495d63fe3b043dd35660b960ef54e245612f801dc7a184032b1ecb5db7e5a7ad5234bb5c5911d7983cceb7da685dde1dced40270a7b1e4a18898b6d4d3b373e834f6c4245a22879d1accf3e7292422c932234c97712bf3071463f0c95aadf781f2fd3036a17af5d83a19db319efaeb58bed64582bfc59d5ace8879f59435b666c91198df66f8d4e4e8835baf6fe65d8}
\pessHexLine{aeb9dbe33ca1f0d6ad092ebc1d417ee56a3de9d620de72aeeaf4e874ba9d81ece21bb753c3797faaaa1231d92708aeb5f9a0ede19771e865d7836363df1e98dcfff778ed80e43d6c234ddc52b375a9dba4c782d79e4fb1abd965eb907a84612e3f70cb1baf4bf5cd6c2d1fbdaf398006372777bdbbece79da79934437dd26e6fcc28977ca5dd3282a702f729ce872db3d15e253fe7cb238dd43b571bfdf79f34}
\pessHexLine{507c99289117cadeae6d24fe4c4020515e1ba555a06970d0f91cfbea959bbda1bd847856a332494b66de23e3468e1a61c06d93af831e367f75a5beb29296135a8d87af0905b6da77b57c0f84d6520c4d5cab479d286ce7e8142a43abcbf400ce63a43b18fb55e7ef21f51d9adf28a46e1b371be31f546086bd1eb76536a6aff8794768be3a470bc94f3d6ef3e9d956d7d402d9478b68676ab5a36d2d59f64b98}
\pessHexLine{91251894be119bc1c4fa55938b736ba3e93d666ab7160621420d3f7751e7bfd1afd4491b537bda76f4d3f123ce68728328c20dc7c00d9f7ef2d91eddafd339add39b83ded4baf2fd964ba2cbc375b69da3a3bd2dc50932970fa10d071baf8d616aaf1e53359bb28f582f2ed9181d980eb0d5b5fe8e604600b609d5ef14a68271d655933ae4139fc661ae8e545e3fc6b1af1e7efc3b625545f2153fd865553afd}
\pessHexLine{0e636a42fc772ae2b8b662eaeee6eb58339e53dc3418ea9ac52c2ce94b054483f58011e204567ed0fc96c98ceff877931ea435913b9271f216fdc799bef6ce16b21d5f4b269b6c9cb990fad3a0736bd89efad3990bf6e384ee55b63635187c5ab255738aa41f1c1cf6390cad13c582ded47e6bc6c6a39dbc6e385c578aeb4af911c23f2c57f5e6fa888fdd332b7bf99d5bfc72153ee53fcfba0b64637e6738b5}
\pessHexLine{2e794f13eadcb2bc8ff1c4b5d2c0dbd1613ae3b679d79270faaeb7e8ff01504b0304140000000800000021009f519c488b0800000b23000028000000757073747265616d2f504553532f436f6d70616374576f726441726974686d657469632e6c65616eb55a4b8fdc4410becfaf280e2bd964d6999d4d881465239697408a0025080ed16079ed9eb115bfa6ddb33b4382c401a11c11883347e06fed2fa1aabb}
\pessHexLine{6db79febcd83c362b7ebd55d555f55f524c9825dcc66b37c7711473e44499e7101df7efeec99f39d7711b31f321e7ccbb30df7923e9a67d12665814934fbf839dbe759c156a0e90be68b284b67b3bbc71fc0934830eec570852ce0f14884091348b4ce3824d19e05c7dc0ba23df8191244a92758015e1a4042767a1c82480af3f8015eb043e1c0f1ddd92cf51256e49ecf94519f6609be08b2eabcd2309b6539}
\pessHexLine{4bfb7736b897820937cb492124defe29f33f63b90861b9582c5adfbe641e1717cc1385fc4a043311b28cb3046dbe74b3f5d79e809757f010ae7ffdeb67b0f67050cf3658e11e1ff7f00896f0235cd1027d3bd40b0f6780ff7d1289ef99ef285157c870b7bd7480b3f692456407147106170714c3afe0b926d99161015baf70b940af4296c687eaabc85080b27b0ef8c74117b86c8b2b6e2c20dcf72d1e56f5ae}
\pessHexLine{e9cb7bd9f5d1b45d1f0ded9a0c7be7bb4681e8e74d243ecd02463b4eab3de73145a60aeb72efdc4b5fe0cb17510a295a096520129f95c21db847b6a3854e21580e9663a48ae5f8595a08b05a7b967a6cdb8647af8618d1e1119a67657100d28413b465cd591192563c2c34c67a410ff86101d6c50102e6238b3d2eb7df20b9e571460c142f4a03c607cc38b5e1a461860c8941da65bfc9419632700d273d65c5}
\pessHexLine{0e3df7b2729272457df2a0349c9af2cc84d68e762fbd78775b77ab2d48cea25c84ebdffed0312c5381d759428fbc4a0ac51ce6b8a81419e91310a5d4dba2bec40f5a9fb4a4932ebc4c36ab8e61731fc4653b0c659472cc633c93ac9d4cc54ddcd5528e742c54f968245ea5715e66815434876f72fd20d1b989e6256549232d306c9a439166be4b71de8a92853dfcedc4568286be2f4bdedef85b98dc034935c6}
\pessHexLine{bfbc91ff14f9d12cf727c63305449c053b9f3df96e8e01f4a77af9ec2bc1561af2c2cbb9517db8f6068654982b5d3548d7deb2b5d32d8b34107bccdc82c56b70c1b51d81c15048dcc3a80903c4be42f09d2f769c01aa460c0b1967285d2993714ce6d409816f572cda8442bfcabc245647a5931591988772c9cc05f93f3a073295689c32bae48bd2f0a17a510a9468cff77709760f8275c1b9a58ab2a322cff8}
\pessHexLine{28443fd0106de48c61946192ca1e2fc7fe23b835881abb1987523459443966944477cb4cd0328c104cfb005481de9be0be17045a1dfd310f0e052eed113dcb36b0f782b521710cb21f1890dda3ab5d186a206f46461f9a4f8c8f69987e3e01d58d106a41bb11516f80ef56e8d554e6163ac4e7553168258e3c8bf61134cb42d76143c5e11c3d14d539cfebda107a978851f4daaeb3c3e9556d5f811be2128497}
\pessHexLine{952cb48ac419896a5dd1021eed58c6d2c6dc9cb335ae74f75749f7bd42289f3bf4f8e4f35b2b8a59d323fac83a3945a2480ddb2398afe312e449eb0af05869a3cde2daf460b3c2ba0a9186caae346242e9edfabcbf889a19d957849b2834540a7ba58ca0d91439cbdb94553ff4d20d9b0afa666ef461e49d76d735559809ef1fc270cdc0f476cb3899cb00a1bfb4afdf1b5c2e1ad5b38a002f7b090c36a3cc97}
\pessHexLine{919d96785696fc6c27aa12ef1351b36ce26712a6ac5628494b12ea8b5df27d5dfd09449f449857833d802273120f8bd27a972a703a7bdcc414db41b14afec52ec2e3ef607b47516b30935b954c94958927fc1014df1526042ebd82e72bd27bfdf7bf14542773ac9451bac194ee2def0b1b838d723826d448affffe4fca5065e6219d0dbaecb106809809105e144b6894f6cbef64a3a640ad44e0d0c1631d9c4b}
\pessHexLine{72878e5ef71b9a6e00cc2d03b46ace98a980534bca5d764f9e93f1552995f60d55d0d1537e17f350a9e4faf52f6a67d7af5f2b3fcd7b2a2a7efde72dcba9ae90ca2b4abb4a5279828db4efd2f0f1d258a582e6a94b238eca3b79ffd58ec1148304835022ff73a9b08675158ea3303f0de84bbb565225c5b36e092828a3b08e5b551705998dcb323d05bda385da53d893523c38094b5c12445729f8ace451a7db}
\pessHexLine{90149124cda9e2b6c94cc34993239710a14ebe2ac155f2185e6ad57723b5942046bcbd6d622781ac568adacd6caa33b143a7e3c11a906044136ec2880f45584ba6de27724ee8cf92da4935ab612784839ad05414229eee0e5a81d2680a4a25735067ede5f2acf52b7e55af956e2a9b582d70354956b0a3a0c3d36be3030d11c5ad51d8ccb54643d5483a25fb0c1ee819b0c0a34f372224549e9c41aaad1a8d6e}
\pessHexLine{a3bd6a671a59509d6014cea1dd7fd5971dd5c13598f5f12ac3e509afca6630611b8feed08fe1a96c48004fd6901fe8991a1fd039e4bf0bf4be8fa60b9c8cb244920b8f6fb0a6c8cbf40cb6f2f69c8aa35aef4ec7db92a3445f143d3a13dfbffdb5e576f20d21f54f64c07bbdb4b4f48eef48c3c6f8ab139e781d397e757932ddf09b2e4db1af3c9daaf9dee0919973b83a93b111fcbe3182dfeb1fb6eb20eb6b}
\pessHexLine{1346436d4a8b600cd75b7c5c6055df96159dbe9d9bf3f496f4d49e1ee900c88c9111d9c89c6a07c8d26cd61bc73754f58dc08363b4f608cd577f9a83f1761d91f195cdeab3c6879288cb0d1f49aa2d5194bf5aa0012eca684e89f526defa0ed6dcea7bbe84edf9767ae315ea62f40af6e446fef12be09bf5df7b932bdcfa96f61cbd89d12c8360def979cc45485284f2a7294617b6d431977d0071d9323965b4}
\pessHexLine{d8ed3b6017a5ab5b5f12a4f8cd0bdf2d724b21fa07af17ecd07fa3daaee79de41e1fb368ee5947bc10f5e05357fb999c7ae4673df6dc9f2b6a73eee9cf4c45564d3466b0368619bdb1a9e3ccf8f6de6abee943b3773aec28986d8f1c6f8695374d4b65bc2825d5a90d0d4ea3e4fc3668dad95e175ccdbe582beeed8c756f6b809d1129958dc3439f3561662c3bfa9e4910a341ba8cbc629933772daf7917aad6}
\pessHexLine{7104e846f7c466fca6e46dfab6d59ff73979a451ffa8ef17c28e3b9a7db63159cca1af94c94f0859040b23ff40e47f504b030414000000080000002100e46009aa670600003616000021000000757073747265616d2f504553532f436f6d70616374576f72644b65792e6c65616ec558cb6edc3614ddeb2b6e170534adac145d1a7551db698020699266800488e10e381235a2a3c798a4c61ea705ba288a74d9}
\pessHexLine{02596713a0ed1774df4f992fe9bd24a591349a891327e8661ee4e5b9ef079997719571cf9b57d34c4420f27929353cfa763c0e8fcb7cce22fd58cc52fd9815cf77d03c2d657c28854e73ae453444f81df161f2a8bc1c4729b73cbf39e197f352f1537007148fb4280bcfbbb5f709dc2d946685168c96a04c40a71c22cb0f58c30c9ef325b0228688cd7525790cd3b22a62269720798472a910f66e795ec172ae}
\pessHexLine{f02cdf10fc1e5f7a5e39e705a808bf623812b387732e992ea5b21bc74ccae5712939b873a4c73c131aee7159f06cac65151177183688b74081d934e3f0228773d887d52faf7e829307fc1997259c9f7a5ecc13109ae70afc18f7ef88027258fdfa07518ec0679db567684d38c765512fe3efd4c28ef0ebbe501aee221aec1f7860fe866572a7003fa90a388383af61f5faaf7946d6f0a5f56f2c2e210601e908}
\pessHexLine{ce02e82fd29aa57ccae95301b3cba370c1b2d5ebbf479e87fe410be5568d49c68b994e3f8036a800e09eb14d6cd98e42877e00a4224c97a030d8e0c4509dae455155fe8465159ff0f31b4822bbb2d4a07da190eec01000ac5efe4e16eb6750188b19c68cb5a844477cb6c3a8563104b4aad55c036bdfc07a3567f30979d6fd4522f797bc4f287460588c2133450c03e7a62eb30e23a3198e755439476eb59ebf}
\pessHexLine{21a6c48fda58ce240de7dad20b8bb569457447c78af2626d430c87001e301d92be135c3dadcd5c16d912f3b2decaab2c302cc382e9635ab9cacb7882b8dbac3a21a103af112d8042210a7224b096cd735b1027b148122e7941a9a8999c71ddd2d23feca581a5308a7d8e85640f0ee15322c40f4c861a60cf1e7428dd684ad982438a9568df9e85d56f6fa0078bb43ed98074cd34d2f9b6528558ad0d60c6438d}
\pessHexLine{8a62b1c2d42b733e63a3069a90fd2d82ae4b54e3471894b911d73aaee5ab2909dff21e8be36d2e7221d2d9543c4b02c043932b54a877120fd691c05c28987d049b389a53a8942866d8888a993c9433a80950715bc5b3b27c5ecdb1a97c808ad3767adb38b8f9c6d6f6014befa84f4dac38f8261a1ba14dfcbea7e456daa672fb29fdfc02be32d9bd19db5b2ac4da7e4ef06b5506075f9785cd71238cca98b733}
\pessHexLine{4499fe5df348b1a99822428ce5a85b7c6d2834820503c91b748b68b04d02a423beaee3e3eca23e50bdd566bcd887318e5c3cbe2dcc24855350f848f239a3b9c8bf5f5edca61aa59cc129909ee0c8554a134f06218c9966a11257dcc697ddef4f0f5bcd6bcb316b619d9c9d92834623ab713d9c39410675ff784abe7a1725377400d1ca1872ddcdc68ab662bd54791f2d2d5023bd6f62ab0e6f0339423dd69d73}
\pessHexLine{03ddd098ba4520d94e3f0f644fc613933ce86a701ab81c42387ea9e1ac996548b460bb00eb1cb9b5b70763740daa4cf0ebd13eb6caa33130ef92444482171a7449778e8ce7e60f7622b4165e20328839892dcd4d80a29045119febff35f5b61444d71e8fca32b3b199331d6109bc232e797cdf54a0d016a2dad756aa7e5cef8800e77f7fb3d04a5746b1c38b22e6977081371824ff118ab2309809cb14372b0a}
\pessHexLine{dbbe8d3434ae3031d1cbedb8cb17bb538a03ef5b66628139107712cdf9ea2336a677f7de96bebcada5d5e1d6f145ddb2aed3ddea9cf5bfaff04a5ce5eec89851b4cbb0befa3ec6305f7039d0dbdcf9ed8db1231272156a4c0e1e68834e99a03f33acb9054d716cad190976cdcc702ddd2c4e97f41025522a3cafb85cd2fc860d982b48231a4437f3a636e547af7f4da2dd7418d99e8e32c9bac9e858da497c4a}
\pessHexLine{06784b521e0cb5b9d6f46d2ebca66877814ebdd69e0d8c8773b2a4b992923c01b885290aef56d2a9abed812bc90d0c2d4e44a28c8e48e7d6fffda7338d3b441b9c0ed3961fba606969ae76f5887e3d1032651bc454389424c11ddd826a37fe6394dc06fd8b0b28eae79cebd726f7a431f4dc3154548891252ddc513366a97ad1401f098d630c5cb4fb889fd24f8985ee4bf801b75c1d24c6ab973f9b8704fcf1}
\pessHexLine{123af704fbc010dad7217712a9feb4cbd2bc09f50049921db78e9a1a2949b1de85a587b5400aa79e51fcc06986d319def95014d9cc3ace131b1ccfdb2c086464f22de4f4df62d7a9f90e1092ab2a5bdf30cc2be258cc0a1ed3635f88970002bad8d9573bf5946dde2b864183b509ee16ba771335e2d431b918f4c086328d810103a47bb7078c0ef4273a2a5d781e2fe2c1e7d2ff00504b030414000000080000}
\pessHexLine{0021004a2d7c8f35090000d420000027000000757073747265616d2f504553532f436f6d70616374576f72645072656469636174652e6c65616eed59dd6ee4b615bed7539c4581acd46815db5934a8b30e9a5defa2419c6461075d208633e0489c113d9228539c9d9926057a5104c95d50a0d7b9e945fb5a7e929e43521ccd8c4676dd1fb44076e1b14c9187dff9fbce21a794d9bce04150cfc785484194b554}
\pessHexLine{1a5ebfbcb8485ec8b266a97e2355f646643a1f98f35cceab8ca915cd0d82df5cf2652d1b7e056e45c3532d641504ef3d7914fc026851c135875456a9b20f460c2c84ae78d340ad782652a611d89739874268ae5881c372aa5809194f65c61b28c592674f14cbc41245e0dea2c2354d0cfc2d2be6f4081a9797a423538112d35cc38caf70c292a7737a3fb122083f8c71b95a4121e56c5ec7a038cbac00c4c844}
\pessHexLine{c53328f8440763a72c64622a740c69ced3999d5833a50502b500550c0cc522169119308a55b318349b9a1701ade0cbb49867287a2254e30d90007c5c14c094d079c9359a70411e6870c41a0bb1e312254bda361055a3599572b31d7fcb111b6e35e564c752341c4483609b34676acab32478f25e1054ace40d1a9def38fbf5daf8b2e6153429fecae0b9987e51a31bb4548d7df18229b57a2111920f83e5458d}
\pessHexLine{ce828eb48fd73a74463fe52b2bc36cfe251b17dc6e6d1c1c040dd7235953d040c996e73c3de5b5cee1e9c1c1c1d6bbdf72b4f99833dd98b73421788b862391f04d0937700cb77ffacb1fe0f273fe1557126eae8220e313e38c733e150dc616ce79252a3882e31338306fd1497d2f0fed5a51a1071a0817a040db0d223fedf6bb3fa3b1f4ef387a8dd63cbab47f2572f239431703c6c5d6887698286a20cc9ca8}
\pessHexLine{d28832b243b631f6d56732831b1c16ed303ee70e4800f82fd4c600c77081b9cab353613210a33641f76298a243c333b938a510c6e000017914d12a8c10d2c8ed6065f9203d862face19dc22f0cde6da2484cb0427843da234a231d0ca0041381258df83d8f8c41513e3281b5d383c43801339a83996d01215d94a414336a610858b512cc44f2194e5d441bfe77520a7af58a18e1cc70004179699802754e2c2f}
\pessHexLine{981d1610e2667e0b0b2a8259a278332f740bcac89b25e4d584d518eec820e62f37c11008cd310f167b0b2ffc94ab8a17175acd533d573ca90b4ad6d090d8b9a13ceb3510d1ee280e5ad7617024296bf4d94b8493604474d58e1c8e319f501613d8a2056a20b9f713518926eff8a8cbf749ba89bba5c76e68b506ca29b81d34b3c1b9b1d7064c334e480b674d8f52662bdac4a26d715a6c6eca74ce9489d37ea4}
\pessHexLine{e6b535336ea85735c74d1566c2b9a90c6d16b4e1be634142b063c3de191dfa887aa1f840b9fde96f4522e71ade85a7f8f36bfc393c8cad20a7a2d32adeaf9335e3ed4f7fb73452323543defabf21927083459f4b59586a08432ca482dca5e0190cb9ec9d77a09daa0139dc0cd93d1ff95d9392d5104ee6157038f908d6b24f8047519420e05398b0020b26ca63698a35672bc71d93808aa280ea37066269587b}
\pessHexLine{842ec49af04fd93ca7b9b7dfff11ae633884db1ffe8a7b5d3b4bf5f9e361be68bdb8e98ffbf8c2aecca90092fd8fe097833e08735aa871e6d37629770a72fcfcdee715b65f77b8f3d8ae0f43c32dbd1e688545965ea9e3338bc876ae3a3fb02ea1019cd550d67d00389aa2f8396bc6a77000276eb94bc4c1f5b685405a5bfd5c0c7f2e86ffc66288cfe63082b35c469876b57d9b2de94dd8f1b073aaa5c86b47}
\pessHexLine{405b2146c4d9e7eecbeb2b67642b041b7c3f43b990438a1555c697382f676f39e4682624be6743113f2a68e9de70b772d4634f515fef11469e1e4d84ee9704ca621fafa0c1e32d0359152bb8b451772a4b3cfd25c61578c21911615dc1bc11d514b78e3c0a4cbb36be898dbcfddb44c0327321a6788c3481c2abd425cf80c16c1984369947a445c7f0b61475cf31ed9e8a8cd272d88e310c25386b30c8fb7970}
\pessHexLine{efea665edeb116d4fed516f5802b5ad5d5a4f0a6c5207664614d1bf6d839f239e2e977eb94d58d75fcac9d0fb24f28282921bcbdef417ba3542ac5534d51dca7252ab55f496f9e3ee2dc9546b3bcc97b28b6df1eed1e43f1b5bb979fbdbb61d7c15e423ef35ea29e25c47ef6fe641dc32e57c72d6ef3ea0da7cfc6c11011952dec7371a74f308823d3576c54385f4ac1a4b2cb6433258633cc92a4e4e5484e5e}
\pessHexLine{555766125fd2c513a226301392edf599d87af4a0f48111dac34b32975388d9d2b90be1622b7cbb35605f043b2ce7d66ad5ccb292339da2eae722d817d1115d85111cfabfbba9210aa36a72687f1df9d8b47347b5e213748fa796ad9ae96c656ed08edb7ab44180c305ed5fcad6d6d56a0197eef2c882b60531868d41abc9950f8e96e767c5d644bbda93fc9a88c64e4dd3b5f757481fbf03b51fab259ef3726c}
\pessHexLine{a8ef7268b7a8395db16f5612ae77b4d8dc2f266cd492be2c38f17515035a574be5c74c0e58151de49d486f45ba60dfc7f69d91cb6bcad0abb5c1861a25cfa1547865c9a774503aa08660b87532705dfb749f9c78203fef2e33920796b50142cd55279d77bacf9e2c087b3227eaed4aecc4e188358413b9b45c3b83faa4d05c2d6c24e8fe0b8a8d43cd1d47e2ad746c72b9b06d6a7f976aafaf9172fb35f172f2}
\pessHexLine{b17db62af01b08e5fac81af624a03f3f1ae3c9f5a9ffba7beabf333dbd08b86fa252386e5e239cac71944ca73948bae1cfe15ba864657a693bef5b6830fcff3b003b6e02c078e40da27af6e147aee16a2b22591ac3d8c74e2d6b979cfb0fee24da54ed11ce9e178c5c848f8da78e754164ca5d94ec1385cd32ea2a0aa157181e13811e1ecbe56b2fb7af9f70b56f7fdb0e238fc030d7208235f306bde478c791}
\pessHexLine{62e4ebc0cac4f1ed773f5abdaf3eb45cb72e9e9a4dddcdc936d73bdbf7b62135c39ce158858d89efbc1968851de15647e6b6c96d049969942e17f19e33580bb88b48d2d92d3c6a6fa6be76223d7eace1094e1a21cbd22ffbd51b99c286375293ed332aa9ca51352f016b3e493583ed6e2ee59703b7487e437bad97f3c7e6844adfacd11f51a2d14d8d75b797381dbc201ea84a9ec8f7de5cd1658ebfd9b14166}
\pessHexLine{1a2c72716e8ebefff92b65e8e1f8a83336d8d10dcceb22085a727e7c655c472d44b7485179ef25f6d85d8ac580f1368b01e99fda2ff75d6a5bdb6c89b0d7e0710bc057b7e9d6dd2b22aa9bffa9ebeefddf9905f7be5634273aab5a5b473e409e2fb1733cfa153e845b398e47b7e9117d7d10e1c7fbef7b16e91c8336bd62647bb7b4770c6634b6872a4cdf6aaaf3f8de8762b7d89f3ee2bdbd5fdc25d5fe6f69}
\pessHexLine{b690521b609921a02e62ffd7d6ff00504b0304140000000800000021001d8c663e75080000831c000030000000757073747265616d2f504553532f436f6d70616374576f72645072656469636174655265736f75726365732e6c65616eb5595f6f1bb9117fd7a798beed268a62cb89aff5d587564e8a16f639867dc001172802b54b6999ec2ed75cae65ddb5401f0e87ebdbe1807e837e87bef7a3f8937486e4}
\pessHexLine{fe95646fecd640242d971cfe66e637c31926916111f3c1202be6b108402499541a2ede5e5d8d4e6492b1407f2b5578a1782802a6f9b6791391b6e65cf25c162ae0f9b6c9e745c29508ae5892c55cd553077f78cf6f3399f329b855390fb490e960f0f2c56fe04c68ae580c29d3e286bf549c85f8b114390e43208b54e7b0900a74c4f191646bfb031580eb82abf5085ebc1c0c5296f01c07f96e151b9864c653}
\pessHexLine{c803fc0a612296ef32c4a0a5caed8b13a6d4fa442a0e4ecc44de5e65b1d070ca55cae32bad8a4017f8fe4ab3b9c017eb0b251722e6f0351369b9cf04d187a5c81acf1f95d051c2355aa2317acad7f00d9bc7dc42964bc592c120e77a2633b21624ecf692076f78a62378b5b7b7d779f767ce949e7386e63ad8337f8301da0c954820144ba1678a07283a871f5690c211dcfdf8cfbf8197c56432c542716bc77c}
\pessHexLine{f0144b3fe1c39f440aa90f4703c03fcfc8389121076f0547c7b0f2a1b996d6f8a380656496f0d26d750c7b34572de21accbc1071b81d0c5221c9f1e90cbd0f7fc1875d608c8c1a885de72020c45d38e66b5c2ed2b030fc73cb56e80d1cfe2ba42286e3af0c587a0c649a9b29a038c21111be34bb03e4c87b786f400cc1f9aabbe78c65e8777c2fa221b020289222460e9205874e0cb41db353d410de65ddb169}
\pessHexLine{6dd04f7cdddf9cd7a0995a727dbfb35164dbd55654b5b8a7a9ad9d9cb0872dd562863592ddefdee53bac73c394a070821f12c4ed4cf2fe9c7fc79584eb69fdde0b9dfa09dcfdf4abb30a6b8d7df7b50ce11a8745398cbf2367c286246dbe8ee00a93220fdf08433386190a5350c6101e786772f5869c9e43080222dfa755ce21d536fc36888b9013b07736c0cd46982f5f54f932e479a0448649cb6649ae8686}
\pessHexLine{b25cdd984c1aafedb84897c06f304d228d334c0f28151df2e20673302e557cc1154f036e9268c928726c45a923f0b62553e37d5482911a6035779a94f07731c47916578c42a6d92817df7378e6cc570f8d62b91cc37318fbf8b1df26954c51bff73b713dccb546d058a6ed3ceb1086fc546475947682b63a2230d9a3af4988c560c46e7bbb2c980a3f9bd356de25461e0d90471b27c58822d21c1f539ca6d0e9}
\pessHexLine{8341c817f680bc22fb1ab292111b46fb56843a1aade8933203be44f685b5431bee798e6213f4c32e1f354e9b6acf199efab8ef3edcfde35f0d24db76b2de85225d484cecd5dc2f41267cc9066d66626990e53313694fa4a69144f08c6dc787c8c23e38c9c4ab7be867119227ba0ae1d0368dca82e7c95ac942d7eafcb6bf3a11bbe11045f4fc4493d6aaf0eb4a704e82dbbebb5756b53033985b84daa6c70366}
\pessHexLine{9d50be7547db934cfbcc9ddc8f8ba1d2317d9df301c61d07e171fcf8bdfb72612b6b4b0303042c0eccc0cc08f57a68e2f721a233cd39d3232c95902233fc026f333eeef7131ac9a13bc67f36add87c5852c3761a6f6f38b616b33925e6921bd4565011ffb410f047cd1d1a5e3f7cfdfae0b08fdb0f2a5f60b70393560cece23fcd5c3d3abf3b014147c0e728dfce22ce94b396290223a69a38a90e8749ef30af}
\pessHexLine{e36055af441787b6d65c0d6132ac254dbfac686b17c682cae3895bea028c288750731e2f70eb15b617288f07025d09933a875115890531d622be5949325ea13b27ad406d652e928c1289ccf66ba1c1cb23dcc3c83122c646046e6990fa3036425244ca946d4dacc0b94962684393889cfa26f82a009b49af9fc7ec3178e4fc539f8af6449c3c36792f98a931d1c9a4a3572327d59fc3ab031aad0d4a65deb8d6}
\pessHexLine{ecd5fe36e336edd2cd449fb90d65a596c6b84b14b5525b0303cdf6ac3dfcd2b58d3c552a6b6d5965a0c3f11787a588836636aa77f9dcac50527d32dda88ecccc4bcec2ff535eabe537b25abfaa6950c39835c4cc502896aeb9cbf3fd08869d904c846e7473d8d45746506219690cb78cfa6dec9d489c17512f75f7f3dfe1e3d0855d081fcb76772e6f2faae9d81193804b73ab617bb42a4cdb13c3cee16c22de}
\pessHexLine{dc8950021394f7700eee2caa29a130246b0e2dccaa1aade3517bd50da2272c2fd12416bc2839882f672e7921a166ae34bdfbe9177757f546264ca423d3b44ce4ed2cc0de63b861a469339cbc722b1332cf202f160b670c1b1638860f9d57969c4bec4197aa4ebb25cb4d68da0b239afccc7dd6eb7d27a019e03686765abed2345a4c3b975d94fcc82cd89e6c6ff09b84d883df37e95009c041a36f6773bf6c7a}
\pessHexLine{928a00d855623f4ad4b6649ed39b4bb63a911cf50b049e7e2732d723656e04bf919a1a781f17fee7df46896acbe103abb0a8369c9a1aa4fc962e4151b59ceb515e2486084502dea248e12319ef2bc3113ae1f1dd28c9943dec3419666c48e35058513bee705b0862cb6a7b1b7121e3758ac188faac30a980ad35d0d673f2e21a7f65988c639e2e7584cacdf9826e5559bac6069cd8097986072d8bc5f7c6b8ad}
\pessHexLine{5b08236bb650326946b34d6cbb02daa3eaa30e12dff2f91ccee0b4baf18acef1e7b999d2f52cbec4adf075976f96c21fe08ca65021705d0d9d96bce957789d5775838923eaa9e9e10cbf4fe9647aed77d28a09d50d483bb3d407f0ce6ce0762b1243ca6dd9d1028b423397e848b54a5e04c1b455f83b3826f836836c038f35bd6522f21039271733f7c95b3596b761b912652b8b22c68fbe5f03896db1aaaaab}
\pessHexLine{9ab7b73c280c8d0cbb1199d98b4a2fae28393a6336126be6126be5df6e07ecf0905e5654831404aa3cbf883775059c5b68f6faad843772f77433d3902153cba508a3562becb19656540bd25e9b9d3770d69b5df7d9ecbabec7d841f18de18c29967014b1d998d755feff22b237e27a5bdfdb8d72bbf40991fe40b543f37fe7627bff0b17dc14e414e0fbe3bdcda6fef8de6457c627b5565dfdc800a8b85126aa}
\pessHexLine{2f5c1e111b9b1cd97d79c511558fff66fb2f504b030414000000080000002100697450b6620900001720000024000000757073747265616d2f504553532f436f6d70616374576f72645365617263682e6c65616ec559cd6e1cc711becf539411c0983596234a462eb469441415040865c9a2000926168bde99de9d9666a687dd3ddc593a067c3002e59820414e812f39244f907bf2267c925475f7fc2d77c925}
\pessHexLine{e9201444ce4f777575d5575f55f5e432a9321e046535cb440c222fa532f0eaf9e969f44ce6258bcd5ba992578a2722660607feea8cd7a5d47c027e8ae6b111b20882477b9f04bf80a7b1a95806b19b0c4b9c0d65335d832860264d0ae7152b4c95c35298826b8d52988a53ae83e0f905572b285992f0048727bc06562460d8028446b9f89a2711bc49392d2df1959b0bbc8eb32ac1354cca839c335de140980b}
\pessHexLine{a50d28b1484dbbd86ce5f453a240a146e3d412b7220ce4a2e6c99e6289a841b1e24314d03a8aeb2a3334786edf0bc315a34d03cb71a2b1ab92922435e38643ccca12172f995090b12530c50391f0c2a01932309274ec6ce4d5a28195c669a81fbd2faa9c2b3b41cb0cb71d057b8f82a06039d7388f5ff3d2a9b54310c89217a063491a1c89c5cb92b4954abb17cf9852ab675271f0538f647d4abb804d0e876f}
\pessHexLine{9ca3fcbb53da30574e927ff5946c30a7d16411a7c4f39ac795bd3fe685e647c25f3ccd16520993e6276c19049a9ba92cedb09cd5af797ccc4bc4c6e7fbfbfb6bef7e8352cd8c33f4d5935feed34f105ca0ffd82ce3f05d0ee77000573ffee57b38fb9a7fcb9584f349f73e4cf0edaf51851cae7eff271a3782900d9e7dfb4226708e8f45f318af532794aee8721fbe8474d4893dfb5a163c2fcd0ac2d7165e08}
\pessHexLine{571cd05fd8d83f07708a41c59363612385a95584f645f8a17fc213b93c160b02a19b3ea2596ac10d4ef35a0541c2e70dbc93d7084b0d61738bc35e3a330db41875cf710b707018402b21ca5909e1bc2aa086c3af20f4beb5d3497a44c87772a01e45172cf32a243267a2e8b071bb12618daffa8ff0f648cacc29146298188a52743dc53584da02310166174f71fc0b2228a608a4c80f4456512c130eceb4de54}
\pessHexLine{a8a5d0a732e7f0e9a72817e093f0fa6657b4d984c71887a4d721ac46a35184d38f61ce32cddd1e292845c693174c7dd8658397e45e8bf923a691a0ae79a1b7dd30b4aa37db1b6c211cfad759bf79867ad2cc88a32fecfe425194156226ecc5ec5b9198345ad26f0831200e09d049b7529430c3222d2ef9082ea3c7e457fcfbc4fa77e4a4de5f3d4791d69c277a760c189f4861c8323986affac0d5d482ea3e88}
\pessHexLine{094d138707564b27ef3e6adae9b00be0c1c061337a1df51d3a876bb75bab11852dd05010ec13100e91d651a45ac299dbc1b84fb8bfe5ab88c531f29f9e7a6d9a5526384b63620659642b38bb4d7ba14fccd82f3f35aae2630bc1882ea798a4485ccc34d79dc29880527cfa3b2890d1284aec7267035b8ed7a3df8b4589538c997c6205688a410a346fbc945d70488902c35dac7e78b36f568e8c90b1ff0c3680}
\pessHexLine{5babba1fac06346e33c664d73efbf7bfb088309811d28bf619512125de9b16434316efa9b4c10d849811225e1b9431ea0b564eb29a673dd1dddd6e564cd72dd9bbcdf8dcac3f635acb78722dbcf8f9cfc1560f0cb0755e6983c8adf99adb7a2ea205de0aa2a99b1cd0daf4ce11887a0ce26df3ea36ae28df4cc55cdb1880f432b08ecd28a790889b11a25739960f3ffdc3ef1a7d7979f5d33f830ef8c465bbe1}
\pessHexLine{be319c55db23a79ef444110986ad5991526c14e003ba19c4c1f528d8140358a0229b7860b74f6961e68986dee162d34baca726589852fddb0ae8d08fc5760b7db475ca27c17a28b42c703848063b10a9df70b0ae5b5aa3b14dab15776e73666bd835bd9c5053b2074fb30c66b822f51763b40449a7695561ab6ddf6ac412695814d4a58ca90cb725b8e3095da1b1048e4156c50ca922c042bc89bf7ec160a330}
\pessHexLine{a5f8bbfaf803bc1fc363b8fac3df71a3ef47bb546c81735faf00d91883ada0ff57743568c3aa8a58f1d287595ff33190a5a6b23258a75891a9cd3ce82567d38eb66e85c1657f1e050aa538cc67acd053aab25dff772c72ec30d0acd399ac8a04b9ed1d293a3031a229e343694facb4a01724bc81742fe9ae91b8f35f94f37c8ae5e5049869e6c899416312291042f13fc600720269e247dc9e7a9a2cde71fc9a}
\pessHexLine{8ba6aea93d805d5de7f2ba5dde4eed95f05d1b707b31ee3173b7927c045479ac63a66e8a9ab36b0971a8e164bb157cfb1f36d618f61956d95d0d14dac2c50a1ab561e5e43fcc56f7b496dfd2ce365b53d513dff3f38aa15a2bc227b7c72af6fc02baf38b184305abc5199fd38100d2b4620ba246e2be39136a6f86bb3222fec0cd80f454554c159f8b02cbc87b139eef641a6574db6ed79b9d898b22670b5435}
\pessHexLine{3f95958a39352cbb92e5a8dbb56e2afb216fdadfb713276050ef3720d9a0926323d73ede995a1bd8f48c12ba3330b76abfaa594f3cdb84a37b1af993a0e19fe1d6711bb4f1d6a553f72f0890386899ca09b4fdb13dd97acbad7bee770070f5e3df5c432ce6708fe60a315838e85c7dfc23bc47e47da43a462344d14d8bd605cfa8f11f6833f6d67d668fe9eaa820b761c67e20b0de77b9f4018842633d822d9a}
\pessHexLine{93db322c497a5d75df0f0f0fc5ad313770f70ece69b8d325fe0626772f31ea16eabd2cdc57663c5862ec157d3978d667a9edd131d904733ab96db4afa9d1dc0ae29d2c6413700d9fed36da65a37a04abcedf9d42b77b7b93c2d62fbd5d6d5b9be60eebcaf62c37ea1b8572a1f99fe442b3960beb5e9f4fbcd76931de1c05db5d3dbe86e95d266d2ebfc65bea11e2586a7cb680ea842db73aee00ecdb0d110aff}
\pessHexLine{f9ebb0928565ca1515944be70fe99a2b13a778e9cf73fa273a8f610f882e916ae8cf6abc2316bc1807487b82bacbbc55f4987e3d69f59ba21e055f38357da7ea0ea136693b68477dec6fc0ff4d213d3ce8d1d5cc6b10e5a56a687a13b0a7bacab1a9989222980147d7f6ffb3eb76832ede684d366e8d893afa83028a07cc7d6655f28834775f4cc6d07f562a994ce96ef205f5ec8b202895b8201a6eb82563cb}
\pessHexLine{291598df61c7046f70e467dfb762e1dd04c2d27e602170bea3af21749e57461e798770ee2f09c025ddb74e762e2edbabf3f6ca3643364cfa04872bdcca6e076d18dd50f01c3681ee9889b47bd504df3dbf31347b720727de645d712e830ed15f7ef1d53a3c70e5f1467dc67047f46ce015f7f60ecc62bf38e176f125124b7767cfa9033a012cedf8db2ded8b78ca0692d8414633617b326a952c5faca507daf6}
\pessHexLine{435bcb865eb05cb67d0e7da35da61247b49f7dcd52eef9efc29b3eb3167249cfd1d4732573ff35b688157dbbf59face542b17cd0f4b466de01a39d4b7646e99bce8b0f8428b142abc0783db2da04c5d1515bbe21ff17504b0304140000000800000021005c573c19470800000c22000023000000757073747265616d2f504553532f436f6d70616374576f726457696474682e6c65616ebd1adb8edbc6f59d5f}
\pessHexLine{71fa547223335db77d89edb6b1132385e3edc26b2440165b62248ec491c9196a385a492e0af4a108dcb7b6409ff312a0ed17f4bd9fa22fe93933bcea4aa99bac218b333c73eeb79951a6e279ca3d2f9f0f53310291e54a1bb8fefce6267ca1b29c8dccd74ac7aff86a17c46b26e41b5ea8b91ef1e76a2ee3c2f37e73cb97b92af81d940b0a3e324249cffbf8d14fe05358203a5888d82430420273c36350325d}
\pessHexLine{c158abcc4e214d1012df40cae5c424c500e1119ca529682627bc805cab7b1e87f0e863cf932ce3052ee25b5c7f4d543c4fe55c4231c2af189e8bc9ef72ae9951ba702f5e30ad572f94e650ae7cae9637792a0cbce25af2f4c6e8f9c8ccf1fd8d6143812f56d75a8d455a2f20529f6ae430e306e5dd509b77cfb4604304ff430633f804d67ffec71fe1f68a7fc3b582d99de715dc442a271d41c6965f70a6cd90}
\pessHexLine{3353c0e35ffe8cfe3c2fe663c89946410dd7e0c788e5a54068587ffb77c217802faa397c4ee0cad109dc177cf2cc0384fe08b60d16c66222cc7381e47c2d268979c362b18418042401ae98858578cff121a91e90bc08aac155f5f0b864d359f61c16e11770d196724673b3c0b102579e67128e66ca1a9808fdec3452a806405661fd97ef0f90a2d1700573395669dcc03d0195f1096b18b1b24629d3137e061b}
\pessHexLine{97f0b4d2d66efa09bbe7f4b821ef06f0938a4f8babe651c8c2308941e19894cedd4ee7b2f4537f37a7010dd7dffdabc56d47295bbc5aeed6dffdbb51a2753a924c1871bf478f094dae3ffc09a603541b192f86e916e71dbe3bd09b8e0d53a7628414d2a078537c2ad5d8c0e25c41892012e3029ffffb9f52b7f6912f294d5d311316f3d1284a7944dfe0d3cc7bd418ce4014b4615188694b6ca240cb7295cf53}
\pessHexLine{66a3ff24d9a78dec4e629cb6af876a79dde08c5df02324a6190c5639419a4456ab18fcf15ce2aa089efdcab287684bc08c67d15c8a7b9c6b055e8a59f64179b6187b714efc126962ca321fa971a424b183ac373c0e59c1a3a14d6d67787bcab1b275626e3b0f115c66f97d0cbf47e8f5877f6e70be239176c02d0ac062f0b48522e98c68597b7c558f2ac78d0bacc4b672e240f3b1909c22f1d7d100b63f1471}
\pessHexLine{1b6e9b9ac82c149a7211153c1d87290f0d56d7c2b9304d5b432f222b0cf818e2311f899807f6794f720c3a2eefefa8378def54049a0a14058e8752410fc9492932552b2b2f5ad4d12207fa4109253f16215b987f2c62570f48a80ede22c31ecfd6b9c5a97d8eabec1821fecf0fb611411948872a2fe262798e2d692d97d92d1702f62bd24d79b17471b8d14ad8b465c5b60a3d4bf2030d4d957e8e2ac7a6dc5e}
\pessHexLine{e674c66b1734f92e1a63dbdc8b795db26f99f7131a6a6b998ba3b9b41259f7b3a4355032a4b1df290e9bb2878fc3cb1a3eef6553074b9d471fc61b2b1cb0d4477019d4bca3900bb8b5291a9b8b3b3b53f520656026ba89c3e4ec54d3ee1ddb016968e3d2dfaaddce916479781b95ff1a0d14895a94c42a051fd06fedb995a68c73417f2302b72857e048b09ba536215bea138667c57ef5b1cedc37afb1239bed}
\pessHexLine{ed9e1c9b07354e6b88243e7c70b4712523b6067618ba76eba0499af6c4aeb06d6a3f23ba4edad24f04f5ce557f02b79697017c290ad759aaf14b7907cc38403534d82650f38202eb718acd0a21b5ef9c67c43fa5898d9d424c2d2bb270768c8f1bf887b07bed912888efefea95232bc9b4c4890cb7b027e341e988bb7606875776f653c53cfb413d4e777d0ec97dc5d2396aaee370c169e9b99f810b247d801e}
\pessHexLine{f19df5c9c31730db48b115d688cf5c961db17454c6416411af3ffc0da27aff32389508fdb99ea2da89a199eca631abdf975b5148a6f554d3ae67f394e0f1ab7e49ce625fd1cec8209f7e6b1b6efda5cee8adeefe907b056ddce41de13d4b2d6ec250ebe3197edc1105c5f813b49b9c74a3f05010363596b6a0f8aa2b9e2b5cad71320c2fe93f0cddc07de39363c7e1e1b6fe1eccfa1747014ae18e803debdb45}
\pessHexLine{b59d6bfded5f812a308be301b406a5a72939d170b9b3b61795d1acaeca90e7331439382531b5cab99e7073723df7dd3a1c5619c3c5be9b261fa183c253e27dd6b3d437c9dad0eb86a0abdba7f76a944276b2fd803d5965b607ebc2ec06f9cc2eac3948d86b1884ebd9755dd6829dd2341d75500ce696b4960ba657fb05ee771cb8b9c948f9985cf84bb5f88cf4595489ba3af9193b971074d68df15d1ee3bf71}
\pessHexLine{895dbe7307e525cffab8569db7f43b5022a8b7346b8f78ce48a5a56c2d219ee27b84b533983c72aecdaa1350a49ca3326e9fcaeda874d683cad39a9db5684f5d07b15d9faa939fdd55cadf83290011b43305ea91387fdb0ada5142374756c1cd3ee1da6beaf2b140b5a0bd77fbd5f9dced7537439459689e75add5d3e59c5017e5a711ce615d7671d61ab0ded174006509ad8b687b1b9bb456ed017bdfd76f1c}
\pessHexLine{16dda67ad9c293ed28fdc843f2dec2c8544846776a9d2adfc8de2ac4d7eddc5c6afdeddd4354df79d629b9e7545cc9e8d06c2279dc3f7f2febba6b4d4adbafbae4da2bce1b8b902e18c397f6e26edfe58cef507d1f6c94df532ae6e9a59a2c75e42c6a4fd67c84b1d9b97bebdc6955f8a5e52859569e75da496e6243b93930f7259f445249544298e5dac2960946985550d7b0df4a13a2355fb0c21038ae8265}
\pessHexLine{d09cad5ba78928fd8d1002996c7ce01d5f9d7e08b0eb6acba5597b268333374a1b1e7f26eced3ad6cbf05a73543b8fc1dfac71adab17bb3a8c9961f6e6f60cbfdac2e09380d546ccbd0e6ea777b5cfb50e020872407c84d8817d9e72daaaca017cc54746e97a8e8e0706f09a7e99c0345dc78f124ebf5208472ae67775846ec4d64eeea8687437328d5d52a5decdf3577cf57f1a67b3d1d8d32d9f18ba3577b5}
\pessHexLine{6675d9b9961577a7f8572470b710bb1bdc90827c465d2597f19e5f4afc0f504b030414000000080000002100aaedd6b47a070000c819000023000000757073747265616d2f504553532f436f7265416c676f726974686d4c61772e6c65616ebd59516fdc44107ebf5f318f36bab810de2a02345c2221415a38902245276b63afcf4bedb5bbbb4eee52fa56a1f28690104fa87da80448bcf30eff24bf8499ddb5}
\pessHexLine{cf4eef9223a99a483d673d3b3bf3cdcc37b3d7b24a9b828f4675735a8804445957cac0a383e934faac6aa41172fe50a54232b5dc57229df375920f8a79a584c9cbcf2a5cd5c2884a8e469f9ef005fec567e0b7689eb83755cd25e8043f52d817f3873557cc544a8f4692955cd72ce1ad098a77cabf60e77eab7bc7945a92c04af491426f127320930a4d9ebb17132e35df17b2f7d740e54ae33a37dc9ba961a7}
\pessHexLine{a21006316032c9f71b04c28c46674c09765a70787a0cf7e19b65cddf7b062787421a7c84e3199c4c782252123978427f3fcd50ee182e7ff8192e9fbf7e361adddbd981a3a6e40ae129c582a73b8aa562015cd222230bc6809f3957607226814121b401ddd4752110bed325e06aa55852f00876ee8d529e819075633404133c6dc275a2446d7d39862cc4a52f48035abc3702fb1c55d9a184206b245cc0dec730}
\pessHexLine{893821c823bd2c4b08020bc19764ddd7645c84183c3e78d2883394b4e6864ef2220c3140a530d76220e408ddc16895dece3841b80b6ef8068383058146862fe0f2c58bd63b94dd43f7d1078db908952c9670e2de8d9d5b252f63726d86327cc11203972fffb8d119b4c2fb0f8b704c0093fecb977fdeca378919596f8c44d0fa12464756b07589617897ce0babc1fa1195b5ea5c19042912f23b2aae331e1198}
\pessHexLine{b06dc856fb5ae76e74a8e0726ef26d3cf2927be0018b12a6529b77ce47757e255e6e4317b29c9d71c849bcaf00b345ced52a489141dff4361e873e5598cf9581d64cc819349a5823b7d020175592c06c8c2d71aaabb62af9e6d262e7103c744bc131fcfb2b266ee82aad6e14b7af1da32079f274222c2322b946b5e2354332cb7a108618cd02ebdd92661b87ce88984880387853d92c2dd9581bf07c80203f65}
\pessHexLine{29aefdf317be8b3e80cb1f5f013eec6255fd8ee7dab53df7b04b56bb4d2ba731a6e75ccc733c51572596c73244f9f7bb803632ab8ab4879277b9cb678146f327b1221db888f8ab0a72dee5b4b5ef7a7c628d5d291da0d43efa5ac305eb89f52ce761b41bedae472f49b8dec492417e88cbefc347602ac38a838595cd5a54bacd7d74108c0f3a3012a6b9863ca19ab855c4e11c5b112afa1e2cd835138ac8b947}
\pessHexLine{76ddd9633c676cd16ebd1a834bc248e829ee8e49c5d8e26f54c367562de637478dd69fb6da900fd0e0c3465a2ba3cf5b7a40235bc7dc8f8bdd0296902f56ab4ec9826437385d54d563a4b3a4520a350fe3886005987d18bfd0535dfb83bc7db5574c60819d312b889887c72fef7afc72abe3976372dd7245df0697c91e7d829d3816d369e108d7b155be0c07b05f7004f3fe30d506a5e57e7ab1ef898ef14cf7}
\pessHexLine{898ca6b97184264a36e7c8a57147f110dbf88ee188994837a7b1e64536f3cad1d03973f3c83739b11d6a0255353800e267833663466211e1f86130e70ab4652e69feb0a3e14e5dd0cc56ab6aae588913498a7308b1b3c69cd360ce2b5cd3e75ce1738e5ae7b9d5e5b0aaddd4069cd89a611348dc24f326ff3aab3614ec14d70ac3f0dde5f35fa880a7f84824f71aa62dff4d8f706d8a453d6c493732b7ce7d42}
\pessHexLine{b533f1be30531cc04c644d9a56c5190e68c13563330a76063ff2304d9c59ade16870e0a78db6456da9302637baf6353d0abdbf34d1611740d608b6b5cdb74c3fd111918e7d86dc5ac32e8d852dff5abc6eea5c770ae5dbea7b2ed926fdf010b4d7b740d7e728613a1f638857d1b0f3f585b7e1c29b7035b31ea4a9b0b3dc63bec4ed17d6bc1b8576c31b8ec9bca6ac277c6352f7dd70bfb4f39fbf7d03b840ee}
\pessHexLine{b29a14cf88299029e9fc9c1a0bbec2f36e9779abc1945af8183e895b8eedb5986dab83109ab4597cbb34464fc2d19516f34e8ff701eb75002b11d9848b4928b68f336086e0c95dd7f073d5a0f9041897dd4123c270ae06b0376bf5da39e96eb59a4ffc946595b4f2aef4ee5fbd38589df09e97f5239a3b9d5ead1dd4825d6bd96f21dc830fad58e7cf86021fdc4facccb82d68bb71d695f936c5e3ceea8a07f2}
\pessHexLine{89c3fbce2c6f8f71ba5c4eda092d3f74d588a65ffef0d3d629ea060898b8ecc9ba5463db4e1b8d14679d69999b230e6c4ae99215c54e42dfd30cbed4a8101f2d2e78ba831301d739dd1cf46351e31be51bbd2610378c0209ce18785135b71b077c725cd3f34506b9357d531a6291c8de5587c2ca0b341a37ae9177b6d83d36265f354c9aa6fc568aac52a5cb962863a270d725ab694d7ed27c6027b55e47ed90}
\pessHexLine{780b5db5df3a6fd9365781e95bbeddcdb1db4b37752aa65864bacf4f6fde7d2734e058dab2627821e8cb0fa78d019471b7712d9277e6bc21b1d1c2971d5bbd4184ef94f7364468ab60d84b695b1939d5abc7fdbc771dede09b405018ba83f87f91a5264851a1bb7448ccfc18f7380dee02b22676adaab56560153ad890fa3647d21d3fc77bcbdb0ce97571f07b082294ea0c7a60afa2e84c70b517b68a5e4144}
\pessHexLine{9b5a05ceeaffa1610f5c0bb2df325f9f49ef30550aa6e6fc6de58a4b9043862c19f142942dceedf5c977ad2b908d07df3f79cbbac58267c69b390bfd50e4dafcd68918b7edd70f533ee1ee60945ff4568d465ca61bfe63e43f504b030414000000080000002100222c75038b050000de12000028000000757073747265616d2f504553532f436f7265436f756e74696e675472616e73706f72742e6c65616ebd}
\pessHexLine{58cd8ae34610beeb29ea682d8a60ae4b2609137b60c9862ccc92351823da52dbea89fe466ad9f20c0361b30cd95b08841cf73287e409724f1e20efe027495577cb926c79d6c3906517acfeabaafeeaabafbb274e8332e2969595b348f820e22ccd25bc1a5d5cb85fa7397f95e3b82f47899f062259f44f2b1389636fb85884920796f5d58457595af02998e905f7a54813cb4a339e40e1e34f006762f15dc673}
\pessHexLine{26d3bcb0ac84c5bcc898cf1bdfb5e1d7394b0af267d6eb092ccfd734eb60acdde8ced2ea50b84b960b368b38dcc4f01c36ef7ebbb5ac80cf41245929611060e7b9482086cdddaf346cc380edf4dddbd8d16bde7da1ac3c3fb5005e8a42bae9fc3c81c1bc4c2084d32fc854e840808dcfe0c4b62d4b861cf7126bef67682d283c7e757c18e807da8b61a0f71100b3e1b43786da3b4609b3351a2830bf30691971}
\pessHexLine{b445472f8f59e6910907cecb4465d6f5d338f310b4a9866ec9a2921770b317f42d0c2aec1b8a85909492808023a33448fe9bf82a17ad347868931efe88e06834f69d29789493f3346751b479fb562331832561b184cdfb7b98d906b67d0c71c4ecae6a00635916adb5d9796d1621f2229e2c6488f9a3c6824b9cfaf75ffbf0e204c76c70aaa78844e6295c4288ff972ae6902d393689a297f0396e52f956b618}
\pessHexLine{a409badfb3a8e2312110a453280b2a8cf0b265b12243959be5585bb95cc3e6c31f970e39da7cf8534dd31e0e846b9ce0d6da1ed43a804111a62b9dc78e590571d0ed42fed176d2982f98ad4924d3ba889e906f78a1e3ae3a75a0ca719ea7f1f79a4ec7e47ad061200e636743cf26584fa68ad04fe4686da58582f689455c0745a9d3f3bc66331efdd30852e7e3310c69e2e6e71f51974e4caa425bc5a442ed03}
\pessHexLine{d4ee6c615b16399f8b8453a21bbdaba81912279c07f8db151cc361d49d0748ed8ae2a5442ad9daf6979e26b0aea4d0eaf0fd5344411f5baf41486e11d9b04f5eb1a0a6c0240687a37ec89205ff5440a194e8a054e5357c6e53c7337cfbbf1954bbe9d096488ff614ef4d4d547dbacb2b490a3b8a78dc56d95aa6f45207f6a1eb51dc6a2b7cfb06dac199d36e9656a3ab522c9f089029fc561d6ddeffd4af5fab}
\pessHexLine{90e7dc2291c01358ab401b3045fba519ea4113c7233e971e4e6a8159c37951cee43ae384a8eac5dac54f45921a94b64da7e5dc6944b57da0e5347ac09bd12f915cd22571c9d550be82c99ea23a7da49c3694fd81af3d4e973ffed4441c90e4fe0b1ebaede466b0a5439bba2b33fda28c49c555e9d550988a4706f205cf6bc3dfecda3d7822907dcf3a80da74ab41dc5cb5dc6b91bd1132d4f79ec14a5d7aefe1}
\pessHexLine{9fdf0d4ed7fa166c2bb9d60d84ea19acdc13bb1b5173389e9a23bff78aab771b36969862fb0e117aaa78f7b6d4e6d45ed186268403f36b593d1e817b85c075cfceb59435db77e71193dfb2ccd86b0338d91a9bdab6ed1698fe26599bbb5f9a1b355e128d19a7932652734f55105e96b819433b5ad4ebe3441f0c2d963910979187f7f278da7ee28c319ad758ddcf6ee1668edfe3ba18cca327e0859f8b8c2ef5}
\pessHexLine{fae53218522d34bdb862fef1d78e793c0ddd9c05a2c25f1dd99e0fa39b077c8c7714702fb8a1b9ca0d5d5df8aea4b762ab047703c00f7c990a129ad6e5ad65d753e5dc1b8f5285f11162d017e6606fd3432d0cf396261a8e7e54677677650879ccae716f062b231ce8dfb0b1d14f0717a8d6d5b41f249fe5c101942628b1747cc0786a90321dae5ef4603629a0cef4b1ceefa0dd89a44e16791fa25460eb38ee}
\pessHexLine{8f99573e2f8a23a29e0cb92f022a97d155b30b994a168d8c8dc7255f5f5d9ae5f36dc2b530535347e789982d383d16a9704bb28e9aa24e7193e305351ee95eaffcf78e96f6808643ef54c9e2418730145cba6522f4abb30f64777b5637efff6d97a75ee73bf534b40dc58c79bd4b72425b2dcabcb6d7ebae19d79764b4c52be6d397c593e0a13f18fd07504b030414000000080000002100cf1127adbb0a0000}
\pessHexLine{932d00001b000000757073747265616d2f504553532f436f7265456467652e6c65616ec55a4b8f1bc711becfafa823c7e2d2918f96d689254b80612b12b2b909c4a067a6c9e9f53cc89e192e2925400e82e0e414047072740e3a24f903c939f901fe0ffb4b52d5353d2fce70b92f998024b21fd555d55f3d5b491696b1749c55e9c72a0095ac325dc0ab676767b3a79996af842e54a1b2f4692454ea38bf7a2d}
\pessHexLine{b7ab2c9773a836e432a069c7c95632853cc07f4278a2962f57528b22d3b9e3a42291f94a0472806cb58f2784d63b9ae59f2fd45686bf11a1daf67f9b853cf88dd4a98ccf0a5d0645a9658b1acf7c9525c8777be45bb52854bae4a1b342f82a56c5ee79566a25756ff495ce168ab4b3115a093f96f03681cfe1f2dd0fbf779c502ee0428578dedb10079fe331095cbeff8b9986b7ca8ee1f70d5c54db60126de8}
\pessHexLine{fb062efff8012e5c07f033d9e2c8b7d9c5576aa98a1c4250b071f78670db292ebffcf11fdbd946c453d8ce561ae5d5c56ef6700a71e1650baffa5bb6273f9b3d043c75da1dfbecf2c77f3a4e11495478c282782a3da7ebdcc8db88049f1ba19e97a941c6eceb9ae884d53541daa710ba3051f445b9c49d4b5ffd1d6e5569a133d8c20e22fc25b72228e0acf48bdd4acee4b6804990a54bfda55ec26451a6f066}
\pessHexLine{4051a75fc01bd21152761d47f8be961b78162ee5d7e9aa2c0c035de198171ec3ef3e7e3f0b04aa3124f6266bd038f242043a7b926dcd21becbd7d13d9a242c225e006b172efff4c3a115da651849648d7079679c991b6804aef8c1b544d5706356e3b2dfc14ca53194a43399f868bc76716967355e6d6f16871aec988916766e20c498084320ea7039081bb9c6df62b58a776de0e018e2851044b88a04d28a02}
\pessHexLine{dabe8fa746433594104915e12012e9920ccc8cc203f0452e6bad45700abbb12981670748224be452b414585dffcd75c86e64180c93289538bc46f3fc3b228e680c69d542b0c6cab86a03942ac7df17aa880c482c820c1b767e67e7e9c36b1847c6a26ba59f958941e0a40fa35a6d72edb6a8301aab01faf04d26a847e49789d08f368ceda7baba1ecee1b48f6d73514654fbd117f01a47e66606c9b7a6589ee7}
\pessHexLine{22ce1166b14a58e1133fce82ef3c11865ae6b957a66a5dca96217accf2a4cf309eeebaae63653d56abc7ea435fa50fbda78ff547d2c764ffee300a127177fffe8751a4c750a4194503169788a5bc5bb78b7b7259cc50c2cdac223f645c685ba4917ae8f2fb7f7546746d7ee4b2b6f86f8ec91964297ab5d7d519a81b96600aad113a790a9812494fa4617f2a4be764c2599a9ba429d3f8ebbfff06cd468ed945}
\pessHexLine{3985a8a4e4a0015dd980ae31f6ea0a5e6a36dfa884cbbffe67c8005d67f0eecc463dba910c815963cea2ad21a399a388bd0f446b241c6933854b99320ac13c8532c8c206655b5cee4eab9306e6acd03d42ba4748d3623d4c88e74c6a6503fb3772370c30d11bfb7073175fe2e040b8774d8af68133950ba9965121433415104398c49ba2c0d5b59267db00edf5de05e8c728b3b8c80a115b06ac2a4364be3122}
\pessHexLine{c7fa1c5e44017cbb17c0bb926f39339c5c617e4df863876abca939864d8ef2ec204b92d254139385991fe091c55ed2f4f1dcf1a69fde5ba27de731f9e99d499d31896eb91bde35904d34578c7a769bf85faff054c8caf38823bd301c908fef3a4a76f775561ecdf25d92748a8822c2e2c3cbef3207eca4d4a6c6f067797d3965bac8e29017918f5c61dde6a945eeb4cc7892d3415eaedea0e7f05d2a88dad338}
\pessHexLine{85123bcea72727f054a459aa70391417d9492c765813ca140d9c2e395b804841685f155a60052ac273ac6a530c43a620255dcde0e45363f966884cf285587d9cb4be5b67908efef737789265712fcbb75558ebb6ea641a7dff8202b7dbcbfd47f72016ab58d38aae6dd9ef27a71dce613b3a3f9cc7b6b2d8c78fbeb0b915a3822b877e82ea34b94dbf581e546553a6bed259385be40515a3e680a1dac32ccad3}
\pessHexLine{10a2473488000b1577566eba65500c7d2d31f49818c6567e1b49c845827fa9652ac393805a37c8459ac782d880082d3387458626b491642f4151a26535d63275541ac4a531aec6ac22f4876876218319531840608116cb25e6a4b1400e8ca336a6b60739afcdc091518b91a6e0fcda163989146d52f018ce2b325122c8c75f7eff870813299a30e7acab9af01412a2c17d2d36d4ef70f8041edafd748e36abd1}
\pessHexLine{c1a7014a872ee6699669d42553393f18f1f986f7239149ec7b4940bb3e75e181ad3450a5b45998a973e34b468c0b73865e9cf4bb2575e740974ff40c2d8fe057a862674fe100850a352a8c4ce86ce5bc2d4a54464ca133b028a47eb9586028e420e53b7bc9eb7e9dcae54f3f31ea56876e75159ed3543e9cf8b59036af260dbbafdbaa9a5a6d4ed9dea61835429338cc9d8182f66a96282fbe364bacc1c37ca9}
\pessHexLine{828ca7947663ac52a14973c6d8bf446ddad0c8066ccc3dcc125c56a09ad9c409771427c972799969bf0c9b6ab3f923186a37c1fcd90cb732cffbc8573135aaaeae93380f587363b3049dcbf77f6ea7fa6d97815a9bd7bdb41655cfc0cdf8ed2a4b1d89bd5522fbcea6bf6faa8a84da6aa8bb43eea8da3b924c748ea88bc4aa47f508c206f6dcbb785435ddda8b9da65dd211a11343581d03eea9da5ff5f28c91}
\pessHexLine{9c4594a753b442a4e439a9c74431d435f282314c2ecb58e813be38136eeb8431a7bd98c31dd37acfebd67bc1df08d09bbc6ec2e7d77957401a0fa00d09b950c82bd6be7461115d55d3eb540b630a8a844ca10089c922fc620abff4ec1f2ea29bb21da2386b29da986164ccd074ff53c9cf16f532ba3851392c724972ed6902096d9dc2af45312307fa46ea6c0ea55171fb1da43e0f196879beae6f634eb6747c}
\pessHexLine{f799a475a15d112275a508cba25ed63b785c82fe930c1f356f32690b8aebbdcc58783008c620329244d738dc7fa6410936f92d3beed170c77d18924734dfbd4ebfdd33d61eedb7d86b45e6e8696ed2cc385ead2356c7b56cd7dfd5ba369a85ad0dec03010085ab8e44c63e313ec9dec370ce70b4f1ba552641a1a09763cd6d06d69e984252c61e029bbf702a635c180242ea1463c4cdcadec305df7165efc49f}
\pessHexLine{117628c6f5cadeaa828d2bef3e52b49175e21019682cd1977be0b9eede53587d6f74da7051dc40afa795fb7ae4a1064ab755724aec1d7a49ebdfd77d3ffdb41e090ed4d8ed5784bd12f546d7d73c5d1c78403aca2f35e86a7c93727b6f23953d963c8bd7b0a9bea109a309aac604899c35c2aab3663f43c1abbf86192f89f3723f8ef1c746b35b3e27dd9b760eeaa451dd8db5b321ce37576967141b079a286d}
\pessHexLine{9c0ec4e951d740eaa89d832987ad1d7ad6cb5eb71eba66357474bda246e2562b4f372f5987bb0a0c8cc1d0c577244510d5959740b07dd23d0222bbfb64607add4cdbe7806ea0db3f9ef1557361dd1ca3c7df79d51b539c9944ef3128fb2c74640e6ba3267139a5d1a9ada40c95e604b936944eab13386d2dfdbc8d643e53d516f89c02bbae77748da17b8de67f05e5325e786ab1f04c6797ebfcd6d7c6760629}
\pessHexLine{b208c7914129d5bc26b22af388e42cea118dd97a23673f1face48a8e92ab9b579382bb23f669ba47ad7323728d7f45f31a8694c51d04fae17a156f711ce8cd434543c1b1bd1b2ac0ab671c4c4f3145f5bd50e58556febcae273c7e71474b69c6f6d3dc7644bf4d27f41e1dcabd762e7b8b46131cdbd61b685d8e78e44e5744ff8ccdc59e4c77df56ac2de60aaf3e56cb8ce7c4fcbc7c40d269a74eb3721fc2f8}
\pessHexLine{8d5b88b76c2056881f4dbaaf155d3f663790ce28af4addba47967ce49db70cc7cb8fdb770dc78baed65bf8faee7a87a38eb7eb37ba3d43998643ff25faff504b03041400000008000000210012ae3403ac070000151b00001d000000757073747265616d2f504553532f436f726546616d696c792e6c65616ed5594fafe3b611bfeb534cd08b95f839db1cb77d6936d9dd2087640324450f0bc3a025caa22391}
\pessHexLine{5e52f2dafd0314681bbcf6d416c87981a087a4b7eca5f77c80fd10fe24992129999225db9b22406bf8d91645ce0c677ef39ba15ea9d2bae051b4a997854840941ba52bf8f4d1679fcd3e605aef3f509af76e7eccaabc10cbd94356b1d963210daf66bf9642c991790f8a155f6a367b5fac9e6cb86695d266f6a156f5a659fd3e3322b9b0fa894eb91e9771858d1fb35d14bdf794ef36caf039f805862715d91e}
\pessHexLine{bd7df346f43378b46349052c49542d2b2157c00a459f90e44c4850192c0b957c61a2e8f35c18c0779573c88414158744954b21c938c18a50486d780acbbd9d9b905b6f12f26ba2a4a9746d0d98c14715e016c5963b994226456df0ce0ddff95f20528e02ab3d645a95900ab3564256921b13a165524996ae598273c0d41b728499023a2be71a453209cc98ba2483ac82461833b8bf8de6a5307c16ddbc1d456a}
\pessHexLine{c3259804bf52085d1e459295dc6c5087c7086ee3312b45b18fa22dc36d2f0b0ebf7bf51dbc7a09f7e1f3fd86bff90778fa902722a55b8f9ec1abefe6bd8197f3284a79461664626791041383cb0f7ffe0a0e5ffe135cfc70650c13e9c663fc6a87e1fe6d0430f161d64cae38c878b6144e165a8ddb4543cb50c5e2b75cab513df73bd618b807b770b8fb0b6ac230a232833883a7c19cf9b0125327c9359b4191}
\pessHexLine{d0538977df829fc7a8b83b2ed1907fdbef5163a610fa62c1d274a1246f476b6b1a82b59c13ec6fe013d5e00578c14bc24f82685149526b6055075816fe08ce5424dccc00d142b17b228bfd8366cab8533fd56ae3a275b8fb2308584ff1037709bf84b59dfdd0439a6488983ed771dfb30bbccff542f25d75d9b5d6b1931caf3a269af33e3fdc7ddb8980f37a38d6f89e8cd8353150a8623810252f9dd99d118f}
\pessHexLine{d0a9b52418b7619be3684b104ae3d5f7ff018d4210b68717dfe05b4c21a7bf9d38bcf896be257e5b59cbfd226106892417e408815b90f6068a30f5d25420ec25d94f7c87c2504a4704ceccd996439e316d45b830d9edbbdd832af98a75e43c660552082f44d9a66343528b8267b8bb0d0543b46e24e931ed8054c7fd3de218d9641a9b5a63f18d771a131abbdbb916d48ec9abe7ea06dd5e0ed269a674cbeccf}
\pessHexLine{459523d089542b8608515bae0bb6b1086ff0d724c1c26710d3e97f8fc0c92004e39995fe96772f25cc3fd06f87bb3be8f2dcd4a64a834e112ebe8dce2ef59a9c00bfa48135e6b72b4be03c8343bf07cb98b7ef0e911fddb65c87352ac7395eb3435023d96ba74bef4162267b6973a3ddeb884bc8d0e6b79fab9f378684ac40e99acf89b9acee93b901379ba31bbc7958215d02da09d3d6a8c1db36ccb72e2be2}
\pessHexLine{b99febf262b01ed8cda601c95d8b9d802fcf71e508a86483880b30fa295180620393fbf6917a79a455f7629b0d12ea08911ce1e2f86287d94f44d00e6b4781a77c4b2c84736dc6f769b45ded09ed1c89c996e45ad2b6a245dc52da19e84d07f241654770e4e905ec2116f291b643948c123c4397637b446079f532beba0f39058f9397f57a9149564baa2def7aecf85971d09a5036eeaf2c8fb47aa83c5e2884}
\pessHexLine{bb692788be0eec4f6a869fb1a3bbc18c8eac9139819433da5cd7dc3b3ad952f461a1967820c0c2839d3a9d19acb8c29d0730a874ac20340a79e3da2b3713c1cb64da569da8e9d12cd3f9730bb6601fc94d5de154cddb13c12f9caf555dd95b25db9faf674edfa23d11bc36723c510932e535d8ca2f7376f62be418bc1a987a7766a3e5a2a97f934b05f0288914c56dd53d43961d936cf59d04e5b731b54ba7be}
\pessHexLine{1ad2f56027319e4ede43ad0c4332c6ebcab14d751139aeab976d74cef4035dfd6e1387bffe6ba84434ec8b6c27a213de74b59de42073065694413b40a456a161647ea5c5b277906ba349c68722f0a0d91552102d96cdbc5a66aa487d68a3530af674931b4b2fb9d5b54082bb089649e0859b415f118260e17592a9a4a2d714d8a673813959d1398a6ce7e90a137eb20d32cd72f2919d2739fdbc475d784bd597}
\pessHexLine{acdd52b261ec2e237a6b7bfc6d0be2ebba80e60c3058f85d016e57d1abdf3f0c56b6793bd90b6d251edb093a4792b249730a888329e4f8917e2da375db3868dcde89a7c1d2d146cf2e6c53f4c45b438d20bd82caf709ab66d4f1326314566fbad41c7dcb1fa4a9eb563770f8dbd7c1620f1aaa21bfa16e05e7149c197bacf10fa2a66111614501928b55be54da3ee6c1d34fb7a244a92ae91115c6651556a591}
\pessHexLine{ba40985c344b7e745938c2f67fb24e5c931e9d12e19fc09c640ac16eb4a666ee58e2b6eeb7326f098d3fc36d4d7e9cfecb958ef2bb5be4706538d08afac98a9ff3cee1cbbf87f945d9e069dfe54ca7e3a719d8f8ad34e8ac18af35ded1a71d7476c4d0314d7d004433141048dc50367f368f1ae94dd216ee399ac6e442c88dd2778bc57e4f81a147d65eb8647e2239a0f09a9e1237302601f6e1b0a0beaf4d74}
\pessHexLine{4c6e048826978e272cdfa113315139facd5af27f9aaa87bb3f59f91dc05fcc5a096f5e979f6a59d1a39ea0812f19b5f04123e13d89e3cd21aaf758d9ed6f38ccfdbc747b7af1cdbd290c1c143522c29d2f6883880867d7f091720abf5ab8c9092b92d7e53597cdeb8bccb26e76b06e3de7258c9504cf6a7d62b3ab16b669bc4ef340cca29372ec3b3cebfd35e46b0a0085d05ec45ee7ed9578b095398a389eb0}
\pessHexLine{faffcaf801504b0304140000000800000021000fba5df4550d00000f30000029000000757073747265616d2f504553532f436f726546616d696c79436f6e737472756374696f6e2e6c65616ecd5a496f1cc715becfafa8638f3c1c4bb24fb2e884928780416a41e83807816ed574d74c17d9cbb097e1d00b10c086215f8304393a0703598eb9e4eefc00ff07fe92bca5aabb7a198aa4693814444ed7f2ead55b}
\pessHexLine{beb7f4245958c56a345a55f358074227ab2c2fc5cbd9d1d1f46996ab59b884c9dfbe529b5556a8636196152a2875968e46d94aa5a208e04f289ee8e58b95ca6599e5c56894ca44152b19a886d8be4c747cf1344b8b32af5c02bc42e6f9052ee3c7677aa3c2dfc9506fbacfb490070f549eaaf888c855b972a8f1cc475922756be4502f4a9d2e79e8a894731debf2623fab72adf2cee8cb3c5be8d8a58aecbd94}
\pessHexLine{79a999f9b5ccb59cc74a7c918847e2f29bbf7c351ae934c4bbad95f8442e856726c6e23c52c0a0105f0a9d96c08a8ce921a0cb7827b06c1f384dc6301aaa5caf91c98f54a0433c607636c1e9f26205da08d5429472f9a98c7528bcd0ee1497dffe898ff2744d4d7873f87c14486032147a0c0fc8162f86fbad8889a96549ec7e281e8acbef7e10f3e9294f31832738a3c5637182372c4a9982622d13359b37e7}
\pessHexLine{06ce10cd355fe660465e7d375822e6b06857cc2f602130996778287c0e64a10afc2c1e7ff0a1080bb05b91a5f1857865771fd38c4e172af72dc7b5ec8a5bc80d260a550a8fe4875c011b3c36ad52bd9e82a980107beca3f7207bc7a28c14984f52ebdf4fe0e17612031e1a9d5dbe79c377a20381cc9f1b1db2f004c90745534c6aad1df739235ddf8a2dc7801d16aded0c7048b6743577723ecfd55a7c9caeaa}
\pessHexLine{f2e60ca16d186337ca4a6419446433e7ba8cfa867f989d7fa497ba6436bdf9b414ef800c8bb1eb087e7f252c11fffdab789265b1e31c1ad9363efb73b92781d6b458202c4a58671ca4e31243867faa2e8639919db11f6ece5d87294be87a925f54a9d8e08773a59751a9c2a32a11526ca66b83922e0a0560aa07701349a79da0f847a39e6f9debb08cfcf56d3092eee345e03b8d1f2100d406418378b845a648}
\pessHexLine{02dc47053d4f8b15c40e4471366ba23b2d8e61248d750a11032440ea8821140df316e1e0e59b3f4613c34128a26bb0dc528b17f12329a3e57f7897217591493fc936306c2fd6d854ad38476f74aabd7d4b5c48c06be11c9f3c0589448ce0f8a336322881621057a102a7ea3a9ef0d03222d47aacfc3297290037987a880143b1a0a2f1d85013ce91aefaf996d1e9d809b8275df63502580d4a5e8384bcfb6498}
\pessHexLine{755af64cae1a5314c81210f30a548e5fe8cf418070f187f8cfc41fbc472c3185b80b771cd0fda3ebbbdefd9e7fb57dd09bab0578d68bc502835f7dcd71e37268c60034278ab39eeb1b34337e6d9cb9d2a01921ab94b2cae9c70d37e464216ac59a7ad460e6752ddccd2f90e0f116fb75c4e0db7fc3467735456b5643f488665bf8b732a85f58254ca9ea438d5556c7cc86f524aa31c600b1db729a1036d855ef}
\pessHexLine{50547347aa6bea5674543071cf9820d989f85ce5992fc3f0f803912fe28e2a5d65b574e044265135ba0ab238d6052cf0f1b8e2ff4e55eb21657951aa60bc8273ff26d6f8accee0b92ff4ddded8daaa7a9b6e89e696c93570f977e3143733953a1a5c6fdb9ab7d53663abd32c87a71fff63945cc7211487d781bc3e51520f6ccecfd9b6fc9669f54740a8c78da12ca84ef6c1b0427f9e556978cb2ac173948c08}
\pessHexLine{1f92f124e0330f3aa90bec1e5e6c924e1e684a1f5bf8108b10e6b00022a863720173d6dfb9db391d6c03a28a6aaad2efbe162f560c64b69ad8155f18959619203c0ed4f92247b70df97737b2a519a8aa1dda8a2c5150c132359daedf428e28c07043f64b4382460d61432e566413eb16c13a2ddf5052ce18823f399ae635968baf6803da912b501fcc74990bc56103816c848ba4781505c74296227253627069}
\pessHexLine{9fd570776588d16b0f2facfbf5f20efce9686815637b0837dfeb945b66b153723dc435ee06ca0faf89f4ecc3b1adda581843d1d98d0974b549ebbefe2acfc249875067c91cca40081760264b39a4043f2efd4556e5fe3cce82d3e2adf9d283db22feb5d4f558bcdf176c39eec0c34b7ca635fe2a2bb4037aede2a795f38ed86c9b9b1f5fd5b7c147a73e6a77240a152b44e4e6740f03cd9de5994ef3c2732a01}
\pessHexLine{5b09c6325f2246ed51787b2cbcaebc6c8f8ff2eeb115fd7d586a39ff03c522a79e81401fd5eb9b7461a0a2ec0a95a7382ee0b4954da8d69ac2898919c86be4d425589400c090618e81b629492cc11570d3bd164ab0e37378e473594e932a46e0e73f10587da6f8a0a1f7390695ab25450774d7149d35dcdd2017f6930ca04f16806fab461254b0c979018c509146d71f132bc60bdfddd911b3b5022707221560}
\pessHexLine{428aea9867393659c90fc54aea5c6808805902460859031e8af89f2db03d365a65f1450a733206634d648a1c41a11fe8129e21adc31d818488a1415dd4a328a662e7ddda9055b8547e43fc36b9df4d90e04ce430f24c0679c6157d93e845c02b2adb8304e474765641e4f6125cc8cd76ee689d8e45decea7deb6fc8c974374b7f67ff9e6eb81747352573a812a0af6880db0e3741f861b41784b5215c3d719d0}
\pessHexLine{fd97704772b2a73afd2bb352c633734a2737ed021ce5b867948fe64e72c21d678e5e453507bbcbe9339b15fc9d97f87ae1f2fb7f9c4cd0c1e017fe4fe4067ee797dfff136991b03060172aa8daf9226a89d401b4e698f021387282ad21573ae124924fe63c83d93d43d59f91bc35e5538f9b5eafb93f22ab3491ac5117c4ae12d174e1ebc5c25fc8b85013a14be57e84ec571d8baa40df88dc537b1d1e8b269c}
\pessHexLine{a2a8850631822cea183fd9d603825b9f4ec46f7c90d0c8ada379edcc7595a2561b090bb3efba634c4d9e098ae31800cde4ebcc6b5cbaed9c6d8c9ac03fd9d2efc9914e9f4f5a3bc8e489c326b28096808c11007d1229c085640519af8214029c7587137deb0acb4a828f950af40079c61a506291e5083e06b546756d82e8c4d98304a0379806e813ea10b819429f0d20540121028cd0c7e93b0ea0370e91068a}
\pessHexLine{0e1a93c2fb3c05e42edb3d9dab41a4e5e36f47922de1d7c08b0b1e5e971fb183c0766f0855b650ed414d831658f1e1ff998108d6a0510f468a2678cf85916d74d0a0d57d382445a7ef32d9b675b3fa01ad363071f58e8645e01c1804eb8f02c36427826dbb376bf65a7d5b648097a76544b1ca3095e21dc7bd612fe5f002571ad73030367926ac7d8297f3013e1d2a13d19f70e870b1341b59df766f5eb31ecd}
\pessHexLine{84b725e709c6880d8d8303b400865a8f0651a2fb16e6fd3438291610f0594022a3622197b902f0a07213930ce3c90b3d57b9a55115206c43c8bea62eec1b6afbe6aee5ec8e89c29d211bdc587b1df479f6b33bf5249b33b45fa7bfc8f1c576ba9c361c11439d4ec4aeb9b9af130916972d00b092a4a2b7f6de8296679b4f655c9197187b5b3675f4add9664a3f7d4bf964883438dd815cb2b84810f67efac61e}
\pessHexLine{93329e11a5b4a6e3bc0e66627d2a53a753cefc5e50c4e7eadf2988d02ed5d907bdc4579d392e66bb06261e36379dd4429a88868963eb2c86519630b28b622eaabc69e2f7196fa64d8741882a5d6471e8da8ea11f61ade7d4d2acd149ab6d84c776cb6bdd19007762a87f9b25d17d5f66abca76d4e0f1a85ae197599cc65a837e5849de65e9fd88aabd61746d04e5ccb7d8ade1c7c807518239647b8d184a4bd4}
\pessHexLine{92f9adda80ca4966a738c7e001805c831394333b9c30430a90028e60c289454f91405923549a55cba84e3aa03a5a6a6ca000aba0623157237ce39d9da794604c81246c857bc5d939fccdb3c4c955a09e32df920100ce4a9e069753006045a903c865500a505c4560b33b4196e5210516218b422fd344a5653b8501e6b96542a5f09db64d280de9e96eb7a9645aca82e9c743eda85ed724801c8eaa893a02f148}
\pessHexLine{68e21e39ca013b13cdd43bef5f694f9df88ecdd65665d40d9bf781e0d8f474777b77698a06d37300bf8a3195b35cd754765d7c73beba21c5abce57bcc08021c9defc3e8523ea52c25e715bb846365918cc42bdd43c0fa147efab5ed3d0607fdd71420a6c3734c2d2be4967eb9ce201bf50a6d64271b59c1fb6dff453ef819c9b061205d60fbe1469c8dcd15fbac9ff945c1510007c837d29be18298cf8b12e22}
\pessHexLine{6c9e714691a54bf4e04c2d163ad0e02ee2f57befbf16fcba16829e3c5529ca1d3c17267efcf7eb9637a10753be0968ea3b8c797b7be2b9d8173371200e4d5c33b9fa1e3cb257ededa1d3ec63babf0756fa1eb610f7c7ad74fec0ee3ab4ab0e71017bfd23207e0fc8e3c2e776a15c63ef729f5b420736dd9ee1ae19b9034eccac4702c9cfe0283afc33f2c6e7b8bae38187d6910e073d67df4eef0f4ecfecb421}
\pessHexLine{eb68d52e793e239eebcbb478b08be87587933b027ca7599aaaa54f6f01045ddd8b15a33b723d76763f7cdb6e9629e5b06280c5f7eafda5dd0f966e37efe371f5dabd3dd6168b163edcab253774772b1fe7daad7503fd5caa7b6bc3ab8dfeaecb51c7569d24914dd654a868b5b6b575a7c96fbbc2fd950a638fefdd7512af87fedc66bcd714beb729709d46ed962252d922b2d788d852e9365d9a9a88edc3d461}
\pessHexLine{6f571860a78cce76bdb5d325b778d32fe7edc5afd7a2de22b6e1d674135d18d37e09f3729a15ded6cb190cbd0395d6f2c40b3e1a3a7207dfeab604b72bae62acd796e303a25f455e7de67fbed4fa859b4968e8252d8c702a12d5b9ffb690ec7ef307800d40cc1ba07e30aeddc704048a2ab0d2e43540154a01052e72d5f7f1ff07504b030414000000080000002100661f9807b50a00005c2900002400000075}
\pessHexLine{7073747265616d2f504553532f436f726546616d696c79556e69666f726d2e6c65616ed55acd6fdbc815bff3af78476957561a6f10146ebcad37b18a45b65aa3de9e022f3d1247e23424872187b29c6c80022d0af75aa0e7ed21c0b6d7bdf49e3fc57f49df9b197e939298fad204b02dceccfb9edffba042e96501779c385b046209228c65a2e0e2fcf272fa5c267cc64211dc3e9751aa926ca9848c1ce737af}
\pessHexLine{f8369629bf027b28e57645c63c827489bf3cf84aacbf8d79c2944c52c78958c8d3982d7993f41f22b1924968cf9a459624b7b4c37cfc9dd872eff7cc135bf3f9254f221e5c6a79b27c9379f842864c441552978a2d4420d4ed4c6689e049e3e945225722a8c874c112258c2e1b9608b6c0c577219cc0fd5ffef1de7144e4911136782260118c3c5c99890842b8ffebdf69cf186e7c9e7007e007586541a0ff48}
\pessHexLine{63e40523916f1ec368817f5f2e1952f7408c1dc7e32bf8ad941e91646da227869fa79fa0d0b1a63b250e70fa259293db0b19670123d1c1d3f27e18c333f8e2183e83337cc2cc09238a80051dfb65be06f77ffb00a3511c907f50207cbe982aa3f53827767ff713d2a07ffb763e83c74f4bd2773fc1b166b008e4f2f57399454a9f5c38cea3a323f8cee7c0d0912c808d48051afc080daffc902b8cac958e1140}
\pessHexLine{7ed1546f25958f505d5c0982055bbe069f455ec0536721950f69888f414471a6202e2c9202ee0185c7f91679818cf89196069612c32681254bf9148e1e693f2cf360ef71c6c8d706befb933fb19a79e0d3e3337cfc583fd0aaa33db4c1dec5a5ff1e3d326e26c2f17b383985c52d6e0ab88273fa343227a74ace99c2059f61acf9e7281f1979749e9bf8d45a178f7c1d29b3dd952b379251c4d71810b72043be}
\pessHexLine{66e3924621dcb9616b36e0fae2d625fd53f053dcd30ca5673a4cce71dfc7ff40c25722e270ffe3bf74ec4de0d7eefd8fffd65a2ed10f6b7e6828e652bd25ad7a8f10e7526723b5f6a01b4acfd546f1534d2db98157c64c57c0f0e95bfd34d71025371a867083a1a5d77e80b73c91780d6c50e712cd3b6c708a9633dc53c44778555bbf2a08e4ecf49dcf964b88bac96b839a2bd1d4bce618f38f6243d0ca4a24}
\pessHexLine{a97a9ec83415d11a378f349d31d26cf0b8401ebf40f395b7144feb0f2ec2b6d0f885c75759043ee140c05d9530bc2514361e5f0a8f9b28f7c763100de20bbe22646ecae3dae755b1ea6158259270b6f4db34f4637453a76e36c04aa56c646a7f1beecdbda5a1ab80453fe98ce65633b3229196569a17622d545a4852625ea98c5c284c37741d7c753c015f79f8e39b40d24f5fe0cd68d3731708805e2759821b}
\pessHexLine{fc89eecb8ddc10d16a653047691dd47173555944323a2aef309b186a287abfb969536ef2cf2bcff5415fd40cb920c5d33cbfe1c132126a32996808a4bd148727a31c383b94eb23d22051395c42511d70f6d2e881a4aa19099a581736958c7d2a0c06e5d41eed77cb5aa5d0523ec25d4d57ebede79d985483ef43b8ee43f1e8308395a9ea35c174a3a0209c2eb6eece5675bb1d9ab3aaaa9b4a03b5d9512a4fb1}
\pessHexLine{d070b5946e2adea2892a54e0600046c5fcd7dda6ef159ce43ee80eb5f329e955e156777cddaa453539a14b3ca1506e1bd9881bef3355e94c4a5203f21316924d691db658247c03dfb135bc6bd5e8ef11748b8a8ccc80e743a63021c5797950a9adb13f51d5dad9c5fff878972ac436a46621552c420728b64601d46dcc0f9006f2ad232213975067023f8667bffa120bdc154fdc9c419dd50b3210352ee76f0e}
\pessHexLine{6157dd3e842555cac82d3d50a514b342497ea7c5cdee6916894d47d3b2cbf05a1edb5bd810f85ab7027b651ce151fc7898803a937f853d8837503e238cc12a6458f19bee580e0e9286b465c8180631111f18385a8041a1d314a216483b05292c9a1bb42155d9335b9b9a83c4af2f125ff3dbbe6e6d97cc1531ed890ffb9c4fa8b4a53f6eb858fb8a7b975958c1aa11c3df0660c7b09d6e583030464813af8f60}
\pessHexLine{1138a4732056aa7304d1d7a0f65a4203e8c8378fb42deeeecce5eeb45219fffb8c2586de10ad134a5bdc11f0b5bed8bbe381107bf3201029ee7469673aa843375af687438f01ccb10c36754bd07e4c83279021837fc2863ef337f8d93890597b655894d49f6cf2b940a96b5c686aa9752e6d2a239803826fd44d7f4c3109a745cefc644a1b4369efe5362317ea91228e25027f63ca83c61537bb768546d3f5bd}
\pessHexLine{97a4113c40ae235721eb3290cc60096b9ec4332d59f74daae7b1910d89291dd37115622bf478bf0dccd8804e5f7d8aea6d616d92cbb5c192cdad8cbb5c539c0ebf1c6e7b8655bf3054c75526582d4435646c3e32666ae482bc427dfaa4d5cef499cfa957eb75ea25185588bb4ede4ac0abd67878ead923daa057cee05e403725b153af8feb4e755a0382a23ef65fdac14041624043a1d3b4098440b92b9925a6}
\pessHexLine{bf482bbdc580be82b0b5d55474796f5442f8b8eec84af1fde4419a0e5bc217171563c0f578940a8529feec0ce630cb89d546ae67fa33ade12674174933cb53db8ce66e33bd713e365bbec7e8d7dbbed7ddd29cb617a168cc31b383b459a3092e4779b43aef5c3d9bd724e9dea4a123cc027226fd922b6a7edc8023de128551eacb1bcd0429b567bac73b8fcf2ac7ad0c55125120223d693773f833ccad611c70}
\pessHexLine{c5f3a17be10199e8d9b999d24f20336f6c70473129e79e1ed19f387833024e2ec5ce173b4595e1b5c3b544d27b139ab6a3d42cd5e412fe261309ae2209818b7cbbe469aaa7f03967be15a94ab5f7b9ab0f0f87b416a2e51141eed1b7d958277fb7a1a462c1b996c5dca42dd5b665c533a0f2cb83beabf26801a981cefbbb3f37ea8f492e98c5e346d8f6e1d567251cd434aad522ad71da1e042e5bffd17892f7}
\pessHexLine{69210f5dead5c0adf7fe2c8e31446ad7d7d5ffd123feac063b64b707b57bef6cbdb04a16ad64e0d5b89a0074ca3114bcb22a6abc251d27706036019bd5e74c4dd36c81579254772a4b15f4f3ffb7f4b1bf7ec00cc10a2fb8eb8c6152509ceb40b0d592764a6d4cfbd2e0c28579c5cb232f9698184ef4dd25a8c8e8d65ba8a03b8d573f94a8ce75f8f9e36b8ca4c8c3765071c75efe74027cc393dbca6b391029}
\pessHexLine{5c3f7bfae4ec3a5f2b6a3c5d01e3117a6f8750e214e4342be3290b1cc89e2d2486d1f5d9c79f1f8dbe78f2f1e7f9f8ba8623054eb9698c5970259686ffff279ae4ed03a7a28ade19962f2cad43fdb3b1ed3ca1b766cd7b89112a0a95226e32b47c1bef20450f7cd5eaa9cc42aba5caa1ce7654da237bbb29da65cfb5db94de76ea019aa9876aa56c23559af1e172c020ecf7749322a3803e9448dfd57b20d277}
\pessHexLine{771c45fc21da758725a241cc13756b546af7747a63259318706b17022527bc7bfb983906cace0dc61450e2690027148a1063c218a502112d83cca317acc5170c088312b65e23dce9fc58831653909796d0c3eb7d4399c707cf246cfdb9e3420eea9ddac42aedd3f09ea992798aafd47c9b783c41fb4deb36e978ebacbfb0607ff2ae16a52f2df62a3360f6dad2766fc375e534deb177bc53a7645a6fea6a0d5d}
\pessHexLine{f1eda2a97e37aa5f0aa5c5fb0b7342599febd6e9947e11833ad1b8d89376bc9eab4f4bcb6bad3f5a61055d8ab2cc267c20575472f3fedc38208af5865d5874508cdb37495267bdce8b57026bb19d6f6d4f9bbf53a8bc8fa872194fe716042a95a2a961ab5520729986a6f222c33263d956a1780599fe9606495b882242b6e6d6755589a666a161139bb14f4c7e69cb90d0c0716bcfbae4835d356d57354b11dd}
\pessHexLine{e8b609865d11fd919b6fb91d3e5dfec4e1aa0d8d5916e5b7b460dd35741c1f3a6e2c0816bab876163d70f4d63048c7681a2be3beef34fe17504b030414000000080000002100780191cd650c00009531000020000000757073747265616d2f504553532f436f7265506172746974696f6e2e6c65616ec55b4b8fdbc811beeb57f42500e5d1683c3edad626583f2ec9669d9d203e18024191ad616728526a9233}
\pessHexLine{9af51a0890c0b06f41909c3707034980dc73df9f32bf24f5e86637294aa319cbd8058c11fb5d5f557d55d5e42e8aa4cee460b0ac67998a855a2c0b5d89572fcecec6dfa8b54cbe8b12b57e16697ddd37e459a1e5cb68a1b2ebc1e0576fe47a5994722accc052c6952af2c1a058ca5c9431fc49c4d7eafcdba5d45155e87230c8a3852c97512cdd72af225d296f1e77e001b0b77bb2de9372e3afa5ce657656e9}
\pessHexLine{3aae6a2dbdd5b8e779b188946939aba299ca5475fdb2a8b592bad3fa4a177385285d465a45b34c8ab70bf158dcfce51fef068393e363f107552a6c5ed545a5645e9d68898b27b052125591882a51a552c4ba284b959f8b449dab6a2c8e4f06a53d9f388b2358214860e19770ae85b879ff37dc62280265db86e22a95208b1015ef0fbf2e9a5fbaf95585a009787a289e8a0ac778cf173832cc70016dbacb2548}
\pessHexLine{09cf895062020b3e80e58f841e0c123907c5ed73aec01c6808cb0911a495dd7d880f38b912371f3fe11643786061713f4fa0099f157f60cf093d6afbf80b7a34924d44eac93511bf8daa71a22ee911b7a35e96923b1745824f21f718812762762d4a30e8481479762dded0c83a0be362b1988a9a7415d8b5a324096119840264a886e3f27ab1608c489c7129de6ea0f44ebc6d507a2782992ffb904e3046ac67}
\pessHexLine{63401b4c044c7cc18887a5fa5ede6345c21f91c7856f3efc8bff02f233381f3f97d0fb0894ec469456378c09ac91469752a4953921e2da345e70e345ab51732342deb495dc4660436382488b3706ab292a48ce552ec5cd8fff4eab11eaa258c8f3c8fff5cbf0e6c7ffc0c83c5339f85e95b2bffd3e75bec6ce24d0dbd600d82c2be28bf289c88a2bf0beb8287402532be889c0c950a399ac8abc24ef43dd2d22}
\pessHexLine{704b26935b8ddcf81adab46ba52610158ea9e6220570157a7b2e4e85cc4ac98d13db78c18d60a24ee17404841388ef728bafa5d878f3e14f221dc1c2acaed4789b7fc4ae3db4e778c2a2b6418b7036ab739557ba80736d51749dcf8b2cf196b08e14aa3998d493afc45ce9b2123fb0f2e0af5c4771255292359acdb4bc14dfe0ecaf8b3db0de7015d8ee39aa9a666f0a32ece239936003e1f71264bae3668cea}
\pessHexLine{0ada9ae3d2266dbd07293e90be11e7d5f832ca48d30f3b5eb4c2e7d578a92104e9ea9a10265f60d271a28c84aa6428576126e7805b3ac5c091ae603821da1590c209b2dac1c4b35228e28f8b460e9f23fde3665558ca6c0e06300fe711d8354be0fd84f0262d937a10a8ae2cd1acb89407956553552855eaabea29fa50475939f4fff45ff6620e108c7dd32f49e9371fffc903721916f3f01cd5b50328a357ad}
\pessHexLine{ce8153d37ca3a10fa39463cb954aaaf4ceeeb245bd3e5359551f0137b0ba89a0302a104501733b2dd129c25951e74979487bb3d189a5a466b1a2a8d46e7111abad2e7cf4e3e5cc11152db0c1511d4f02ce931a7008650e0982fc12aef4c0c4f88e88bd0197a8a2e3dd66c6b6b0ea4b6b139196d4571036454a71f9a7ff7991941e79c92c2a2befc468111347008d076cc4e16fc11b80e26b9805669b4026cbf1}
\pessHexLine{57147351806dc3e0ccc4e74ba80620e76fc22e8f3b9059c3e852027734f1213101833bc675ae2ec790c283ae4530af73b11693af3a0a4285ac4d0bd81f89bb6ed8f016659af126d612d19040eb262818ce1962a1842c31150d01ca45782f347670df1a1a5b6080c4371f3e18d49b63bfff3badb113882f00422bae18b6a4938dacc21013d657ab09f538121853c2284fa62e193446489e73cc4242baae6559a2}
\pessHexLine{2946b9b346952febaab14233e819a689f7e4b52ed47ba5860ffb52c3054c0a2cda2788316e095e782c4e873cc14039f00f7f9863778da8d1914bd2db60f1a8b5cbd15dfa6828a93d7e4bde68d80926ca155392659b869d3a79a8e541840bd952e540dc26926e858fe6792b736aba6e455b34a6df99aae218cf751c676ab9c4b04cc3c14c97f676a2ec29e8c1e6f338aba1de38c7f822b2489f03e110b9da3843}
\pessHexLine{96673ddf0014dace0369929bad75183d0d6f253b9fee76cf6e7bfec6d87b17916b6c5cfb596213f39a82bd897bdc0185b95fff3735ba1165881bbb2215306fdf07b8717c2fe0f888241c59158ddac6bc77e60b6bceaec3382a213549cb45946548c5be8d9ad40b6c940d535f41e608266dab80c0c6df61bb3a70ed53d25e0c3649774985a6e7c6c62d3478af8169129c5a8422b4833af980b7bdf1a8cdfdbb1d}
\pessHexLine{53df296b94d0b19633b7ae6bda6cced89ebd7a8123e21fde0347b87dbc6d2e16943bd2263bd295cd2b871d4065a8b3083c9b8408b6e036dc046ec39f21541d8a9437c3f6767723ddd96402852d66155e71e2fd4a568ca04251c0d4387c8378cc5aed3b19336783e1b9d43954b924de6cf331ac93b03472009364a13d3d6403abfade29bbde236f329799abfefc0963bdeeedd294ff8351ea2dcae1c21e18c965}
\pessHexLine{fe6a8fd45f6f1fe456a20e2f9b8753985ff62c4c4a0568334280a945334901af151af4835aca597fb67e103f88f4bcb2e66f4e9d17554ff1f0b4d71bed0139783ceea48f1357ddf5f070eb62c4ee3a35cb22b6bcaabb31e950d26407c1946971d53a3ed295c5accd3e5e05045baec68fc6a760a37a7c3a6de3a21d2efab370d177c145df828bbe072eba83cb6a0f5cb4c165c5b844cb259cf8ac9e55d74b3996}
\pessHexLine{6bb42128c2e007658b2e404216682ed4bc60d4bdcbb3f64259e3486ce9d7dc3fe585dc1672455b4c680bea2beb19e8297d626f2bc97ddada4c95bd3dead11d4f0bc8181e11392a7e3530e66812101cb6a7c3656598a8f28f0510eb41698c697745b44b5cf4bcd9a5cb605dda3214c13a33a5973d2399d978b1d44d2c58372c66d0838d835e96b66ad3760e40d1946f737c812752303dcea44b28d912cab0cb0a}
\pessHexLine{326eace15ae9762b9ba6db04d0ee97b93abc5b09d7ae9069c0ca2fd9e4622693031eb486c6df1457cf19346c0d5aac3a1cb6025a4f5187b72129de86d4a6363f62301b37eb2bf0b6bbac7f018aeb74180a3d160907f374f4567bed593749fff8943d776fc76d711a5510de62c043ad7e89fddd3b3f1765f13fff4e8204d83fd5f76bcc7de96363bbf6cd3002d66e91ab515b42432d0c2c828aae376db153e78e}
\pessHexLine{dda3d0d4bb8927e3bc7ff27a6f03a5e9ec19f66475cf6dd5d6349751ae7b55efc14b3b8cc45d95ea5c65d70bcaada9b1f8bcdcd8e4c0bd2a9f32a724322e12f9052f0f0374abfe049875b753c1bb38c7de0c1ef7708efdc7f8823335101339887da90668a24535ebf68bb8c64be96a207097b1f630eb21443c6096c167938377fde4cc457955edf6626a0f93f117229a0b76083374bce1e43222352697faa517}
\pessHexLine{5b59f87304302ee5d9caad2041872f86a685e8cb6b054ae8e4345bf3504fb7bcd94818cab0110b4d298ef25866d32e6bfefc4ed80624e8e0b546a5031aeb7dd188d3283f975b3d74234dc0b54da663d7b6de87d0316cb7a60eb7bb3305b84c4eef9a1f6cb2c59d5e5e9b55c42d5e757a87c87f4f57bd67ca90a2c4320412cecc7b9317519c1a53526573c31d897399d748d4fc058d7daf47b700e8a3e552c66a}
\pessHexLine{aea479e5d87ea1f76255abcb03bdd5db23b4dc7cfcb378bb1627277d8ef1ce7d5b56bc8488434400d1a7c31c23d1431c36a85fbea49785f8095ac79fc8d65d2c81d168a7214c71a3c3d6561802511f34c6f8e1a617da3ab4452b5b77eddc8cc5914e0e897ea75a1cd3fa13b1ccf093cd84ea9cf6258e9fa3ddbcff2b6e4982e1c4302ec0067b5af3736d7662f3b1db8dd00459fb24d906e952819d45f83ea65f}
\pessHexLine{eaa8d3f6a9858411710f34f60f535712552c93b37a01aeb411a5487ff6cabb3d96ebafa3ee0a3ecbba5c8a6dc41b8a24db2cd29ee45003e7078700224666cbe308a686e532ca777f7176cb076795fb260e7ff2d0cae2d16c7486fb80711adb1962c52c90f97c636ad67acccac2dbfdf6cba4253e2f31955c874e9c92178713bb574655ccf76f019c90d669ad3cb107f77769e8d9043fde07151134296b102414}
\pessHexLine{0ebb0b3e684443b2a73694f18801eb3d833745b97385c67dd2e5c808c1810f7fe10d1dd52418919a8b8fefa2fce2701f087de2cb0edf0c3de93765dc666ccc48e0a117b7bcdfdcd3cef6f2d3fefbfb5b32a70643ffdb1cfa021c5b5fab3c29aec60bfec69c46adbd77a6bbc73d6df2868d4d8e3ab6df21d296a5581fc864c561ac27bb736f5111a96e396d32bffea8c2b3bdb745f543b0bdfab5795b042c8c0c}
\pessHexLine{633efe6afb703722d7cd31ae1a32d80811cd9bb6c0bc161e9a75dc1e26e09c1a67d8ca5cecf4f85df715df71d7afdd4be37ae164f66345b2dba20d66d60fd7335e199673d4b05bede0c526416ea9dcad62be429379d2f77f3efc1f504b0304140000000800000021007c04c1d309080000ee1c000025000000757073747265616d2f504553532f436f7265506172746974696f6e436861696e2e6c65616ec559}
\pessHexLine{4b8fe33612beeb57f0684fdc4ef71e277176e7d10304996406692c1648d0102889b63843916a4a72dbc92cb0c06683ce2d5960cfb9e490ec1fd87b7e8a7f49aaf8d0db6e3b99c11a302c91c57af3ab229da9a4122c08f22a123c263ccb952ec9cbcbababf913a5d94baa4b5e7225af4a9607c15fbe649b5c15ec9a38fa82c5381b042a67921431fc24e4315fbdc899a6a5d24510489ab122a7311be1ead6d909}
\pessHexLine{aaf51667edeba77cc392cf69c237fd774368073f615a327155ea2a2e2bcd5adceccc539551de1979ce9725972b3b7455d2880b5e6e9fa94a73a67ba32fb55a72d1e68aea3da31917db205853cd692418f93a230fc9ee9bfffc3d0812b6249150f1eb27aa9225992430f30c14c8c8eedb7f23cd944cb81f83e7089eaf620a4c12c2a7960d79b8080889d4e6a5ca2b41d14d6492d1582beb0da024d1fcf5d44a93}
\pessHexLine{65fa29ce9d2a0b441032915624cca6f828c9876df58d24d4ca4878ac9c6cabe04453f9faf2a6e2eb51eda6f3629b812a3ffe2c672495bb1f7fc1ec2920bfae499932f06356eb1e22ab776980a53dac30f0f2aeb4564a501bcc58534116f0f27041a22d304213c8979ef6ba8ec263147b72c41b030c49c120699ef2152f8db7a7d6d57c49f65a87ce9476d40d8cda41982818d9ddfd6b340a46f790ddbcf318d4}
\pessHexLine{7ef2aa2d8e50bde37925c5d6b8dff0999184970c340f055b96407d7dc03e5595054fd85b31721086dd773f11d475cc4470fb714668be4a2101a42a4351ceb35ca3fd60d2c0948417af143f1d61bc2da2658d703113a8fdd39a71df8ee9604834a189b6614c0b56eccf5320faf57f2d3a942ac6e90ca5be6d1c8499d924c48c0cc70530bc364b09a1790ede357c8bda516e0e9e20b952e65e53ba6624452b6225}
\pessHexLine{57fa915e91c9b292e4862c3eba172f6e0c364c1b6eddd036c8764d28a4a62352195bd151237d7a7a8b26d1d6524faf3f30bc83fbd6c89135c3dc89d51a2addc9a5c9e89c6bb6e49bbf4a5393bae9804b06bb7ee1406d5e4970a3cf161b213703698f93a15a864ba5a910810fd3069e0400e20d2ea449a25951384bfd9481e5e30215f870ef45d2e358f1e27959f382047c4846400b0cbfa9cdf506df5b31b97c}
\pessHexLine{85edd49ab5168197e66c63f3776f829959bd147ddf662c0b236ec2856802d3183fc95c596e51019b15738833237f0eb15e93839b106c47b96c43e3d2472704567584eacc8b60c77f0e6a862b9a8fe75d8a83bbbb7fa433f22783a409491d561d553bef2f3cc0dc83deccbcec05208017a38240fddca6f5161c2c53ef3962507a22c8196955f6dd373f4dc90318cf05f6c1b8ea01c4bcec5180d8e30422dc35e0}
\pessHexLine{6b778bdd374965fa71a0b8e52562ce1bf21583d9c5475d04040e527450509e1b172ec8b965dc422ac8bc2a2a60b7b580ceb02eaa3806513c3dc8bf017dbb5d408620ef910b370d98e6d8d730e7869d62c26a668332d4cd1b60c8c49e8dbd670de0998125b000d7a3ac1e4501e71ec3c027b11980fc6caa950bfa488cce875de5c4983e350144b4468ba73d99b73c294d559a98a730025b92e2402e9c03785cf4}
\pessHexLine{15e75f3170483fe3d08bed312beb106bdb83facf671400a312d06f85f607daae26ada74ef9115dbe00658edf007e239daa6a879d8dbb41a830530966616995e9e997f0e5d2a8678233b277177bf634528f651702a7e17a5d0f49c1259c18c137c3928c981ed2e415d86a7b3afaf640321554af30131e11e4fbe17d41f088f902747a54ab845d91345dd1a02f9cf38caebc470de106096f1936b32cb9aa323b9a}
\pessHexLine{9ae514fb2d2768631aa83e902178a5502a6020a92bde3be9313bb5d2778a26a55db56c006d4dd23598b0f698a6a2122f16a08e6ea0149aef1a6a269ad2aaaac633c00b170f166e6191f91e5ee825eeafc5b6bfdc1ca4330db2a1db7651ffc2f812f3f828e03c0914c7ebe40011a54344793184442b6fd511866d8497d55e6d8c6cb5c0038f871826edbc6d8c35ed530821661acff9492b5301e04a982d0cc384}
\pessHexLine{c5d066db4d9842c6a2e410f2bcf67a2324ddea1909df9e906d3f641eac2e5aa8e9e0c93b630c0687517c8e057372de657318a081d5c7b29c4b5a3e012c0da59292ad48d8616b2e7380d05c9861c0fe066d89ba9d677881677d110b55b08e23bab800464f6043cdad6f608798cba4692bc377df7edfbbac7ba113a6b95ccd13b6e6e6d60c4fd434cb61b24a984d7e94eeb8c429b6bce4cda89aaef7da804f0fcd}
\pessHexLine{6fdf18af5964edf16f9c2194a9e5342a005bcca6c6d1a6623795e1b46361ddc01bb408599697dbdf73543cc4a769e2ddd911c0c1f623bff30439c09807a49f733615bb17a0495d24ac5f637c6f9d4601f275d2ba16b9ff6c1a7884eadda8d4b31def994373ed28230c4fadb3e1653314127b7d6754b26917033b70447cbc079a966b77f70336bf77775eb839aa8d18341bf47a76e3d73d7568fc7a02bf915a8f}
\pessHexLine{36b50eb6bdf3665165d818c24fa77822eedf53c526236751ac16339f78e84bc7c31e39c71ad170b4630efd560bf1ba719856696ce02508de3f3b238fc01ece12522abc402420a902cccefd1f1633330ad80139eeb746aed51a765641a874f441ddcbe5946b729b22dcb14d8c1718bcc094100c7b51e4b5122a020990d51a6b3e397bbfde7396599830704dc89215fb7fb7869665fa09bc5b39fb8fdbff1cbf63}
\pessHexLine{3923173317c65295545c5aa7b8b611ef1ffdddf7493d64e7e43019938ae76fd611760affde39af7bc1bbbbfb6fffd6d715e2690fb57251156397c7a09f69c116f7b5604d9b61fe5581efa5eb34d8861765d1c9953fe8d360c4dae93ee7f6baaebdb8da9ae91e7a30015d4b67d3d243b071daac777d6961f5b2be7fea3924081814a891bf1b7f03504b030414000000080000002100270fcb5d95070000cc1900}
\pessHexLine{0024000000757073747265616d2f504553532f436f7265506172746974696f6e537465702e6c65616ecd594f8f1bb715bfeb53bca3c6d62a718e6e95649dda97368d912dd083210c38331c0d6747a486e4c8bb2e0a14681124b72040cec921401220f7dcf351f449fa1e39ff355a2986817617de5d917cffdffbbd477aab92aae0b3d9ae8a0a1183d8ee94b6f0f2f9cdcdf213a5f94ba6adb042c9d9ece357fc}
\pessHexLine{6ea70c5f437dd6f0d8efa81d976062fc95c033b1f96cc735b34a9bd94cb22d373b16f3498e8ece6f30adef69d77ffc54dcf1e4739688bbf16777d02ffe996bc98b1bababd8569af7b8f99d3fa92d138395bf88d40ab9f14b379645a210f6fe85aab4e07ab4fa52ab549063f64c0b16151cfeb185a770f8cfb7ff9ccddebbba82bf651c52a18d8558299d08c92c075614ea357ac12a889da6c280c583b156c690}
\pessHexLine{e8eeec12aede9be11e1abd852dc31361ac24fab4b262cf619ea0b417a8ff160e5f7c4372039867b478f8f25fd9029ec0e1ab1f20812c98017ecd45731c8f45f8f74dcc50e704047e2e41e3caa724e399baa345886ab2cc58bec3cdb966f2f67959893dcc9d32defbeee8f236001d2cf7ac8095a382b3c74b7ffc313c09e0a9a3397cf96fc81b1d17788ed4cf71f94728ddd99c4ec31fe1989d3fd64846f301ed}
\pessHexLine{cff068ee5ce3c933584d916670453a74f4dadb0142c6e8782eed271411d32af17405d13d9e5591a5ec397cf7538ec2e8df96dde14f5e1ebefb994ef58215fa584f79c27bd987178b47b8d862d47c0c8022e34280e7344f85e4b5c48fc263a97826baa724b19a412695c5858c21bfacb0e8d91c3d22bcfea0b67cc370db603d8392c53dbcea9443ef5b1ef2322c786a89780d0c7fe764b5a36bd31255e29acb98}
\pessHexLine{87861758ed4a9fcdcb0f8ef232ef65a6f125442482d60545913ed1864f69e33e124353b3124d0e354afc9d8b4d66619e5692e2fe21cc7705610c4a75fc7f080217801c59ac60deee0a7804ad06fe601b6fef48fad8480913be178c902a8c54251364d0700a7c00893fd981daa3c62d936be47d3d38bd82f7ebc0b880bcba0e53a5b755c116c02d5b53f05fc3abecda07a265f48688586428566fb8564ba49d17}
\pessHexLine{3c64d20a73bfdda2be73da964a4abe8130088e431831c343212d02202b4257ed93213c8d1f3e8e93188291a2d5876baa0d1fa9f239e28627467eabf1528918300c57b4b40f068cb338f3b9e762efd1a5818a715620bf39496c156837ae6a92f34465b7d180a1481dfa08427a79567f5e20aff75b33901ceb59b9a8fbfa4659984f8542020239e1367efbb536181182d60f5f7def8b5df250a5614175ac6a7d7c}
\pessHexLine{8e91ce0b5a5d10d1bae1d249e0a5e3b4aa25b85d5345c6d6bad0979729740d781bfd824a4eb724038419857f018525dc484391a661ca0ad28790a7f727366fee935ee82996de88cbf82c88c9bae5b2ab4c46a6da76456303ee4cf5a66594f7bffd9235d8d979b1313e1bdb9e5d647b0db1da21958bc2708597deeeecb4d9e759a0c908b91834e79f755b15047247d576755c6dab8bab0da092a92a928ec76b07}
\pessHexLine{c23cb9a9b66e9f10ecf0c5d7548286dba5a9b62129960863b5887c5cc8c4d0411dd56db77602b65c5b0d45826ec589ec146ee56f895cbd0654cf42d86bdb3ef6bbe68b9afe3c16e60d1676bd6b04488f21e2d81cf867698a6eacdb58b4c47aed006792b874c42c45a4af6973a219c26549e95ec332c12f5a80faf7a24cd1601313c3a5a55cb929d77952506fec5272c724ca265daf9c3d987bb5f8a0c9bc560b}
\pessHexLine{4f72eb5696b73438f5968d5f363b1cd3fbcb6e7d6e28faa1116f10e2a260f9017dbb53898745971d4be38aef515f184df78d3f6812f5de198e53adac2a6a6d9993ea18b5a50ea87bf53eaddc09e4f05746f510852c4930a7719c2a485dc74f167819d0c2120c6054f95dbfffebfd14f69ce8115d87c8db0e910f3ac41c8388a3a3f494189ca067921467fa4a7d4c5907985437d991778e3a4f3f9717fde4a4a6}
\pessHexLine{24e807cdb8c8743d1b772731e84e47bda9d70dc584ad3ef52e04693f078bdc23b2de4ff4d1070d216bf57e41e5b5f099be9e1d77996997f5e3b915491dd07cdca74e069588461dab748d8c4a301b6e3f7c1b38dd6784774cf97b1a9ff7294a1f39756a3ce1e2610767e45664d5e48bf7f5baf3512f6df23a6df256dec4583348fa7c9cf49b7efa1ca7fed43deb5d4f433d778d1c865ad4b5f390c7f47e3db0ff}
\pessHexLine{e241c5797914fefc9c4e1705d1c78fe7b576539dfef4ede4e20be6454f1fffebe6ff7617a1876faebc6c7bc5b5dec0bc379e3d7851aed59f9ab7ead9c33f52d035d7418a0e86ef0a3d41d4e0163058e852c027112f67833e3e68d7ed564c5b138f0f4973ef760311aa346f6a106fe4a66df6f5a83a7a2e20f131eec619931b7e1c84c7104e0722ec344f3ac31b766d0377af82d7b1ad30d4fd973c973810152a}
\pessHexLine{be35c0340796e4180469811ed1c0ddcd313dcc1fe8fe88d72063e98514a728da3690205e704d60430f89fc8ec596de16e91191de2941a56ec33f453a298397c5c69eb72daeffef57c5b7a9a4d722b159bb3b5d53c3d73f317c02d4f50be0f1a36d329aed0b5e0f5c94a7098fb1b4bcbfb320a8e577ef7fa39bb9a89b58dbbef2de183698e3fdbb693badf6a6977730c9e7b3515f73ee1bb5f952f876e3b373e2}
\pessHexLine{c929e9acd5fd59d53d5c3a183e31699fbdb0bceb2b4b61cfdf40a49b034eb87f3c0e4f79adeeacf2c86bbd3ed8619df79b9bf51c00cf665c2653ffa1f25f504b030414000000080000002100d1266190940700004518000026000000757073747265616d2f504553532f436f726550726f64756374456e636f64696e672e6c65616ead584b6f1cc711becfafa8e38eb21c873c4a5a3b9028018605583095d8b0}
\pessHexLine{400c7a677a769a9c97a67bc9dd4401022430ecab01c347fba04302e49253eece3d3f82bf245f75cf7377872615f1c2d9eeea7a7c5df57575e765bccea4e755eb65a622527955d6865e3e3b3b0bce8c58aa4c99eda9d29530517a48e869995722324fcacd590559cffbdd6bb9a94a2dcfa991d63232aa2c3cafac64413ac2bf989ea8d5e795ac85296bed7985c8254c44b2d559cb97351c8bccb3222a6355ac9a}
\pessHexLine{d56e5ad4f59665dccfcf645dc8ecb4cc852a862367a68682f558ec854a0cab1b686363a236ca3979256a259699a43fe5f4906efef6c39f3d2f960965e5f51722561b9ac5187f0e5339dd7cf33d4bf83453ed18be8d5b87afb41fb543f470e111a984527a4c8a4c0a1f62fc9099966e78d10e1b3778ec791f1d1dd1d7b22e2955ab94a2b2ac818730529340687203f0695d2873545bf762b552460774f451eb36}
\pessHexLine{b6e6d99bb5baba87e70fe126d18bf2fad46a8393708b6ebefb2bd90168a45907889df4e93a95b5c43a533e5f17b441ac74f3d3df37c195c8e6946008d17d4ccbad55bddc8691d08821cd4a18b578d8895ffe4d1ae925a82cb22dbd6e8dcc491919ca37612613c38bce69adb18fb409aa1a7b599b6d700c359869d5f426e41b6b62d1987046d64b0d458f26ac6526d4324b4295246122b013ce81c127924b1e70}
\pessHexLine{e22438ee8da4e24a529a32c40a11a68cc9724b652e57a29122ebc0d0344298b3cff3b1da138e2e55e7373ffd8373a8b83a80f2ccc1cc985aa8df174a4afdb9f56f36a9e37d0122d5aa6e7c053a7d5a50035901c47ef9a7ab927dcc9c8cb49b7af3ddcf4ea6906199842bc31a477216a3616cde00f709686a941a3415bb030848e0dfa651619df2dd8e309a21b68542b6572719c6ecaaf1a087ea06e1e41d9f84}
\pessHexLine{e04a500f3c3d589e290fde7cfb97744ec708f61df385ef009ce01cfe74a2c6df593b2ed9361f6d3a1926187cad8ba4cce24e12239a691dfbace9f1a38f295135eae62d09add779c594891f8e8452a6b2f64726431b2e7390a840b6b1258d4321f6acd3b34b4cfff9d10aeeb20ec6025d9411242639a793d904c75c18f87f7298866a99a842b2a12013da3cb57cf149e892f382053f09fd26637698a93512f2c2}
\pessHexLine{3ecf4f02a55f985b178095ccd93a8afa45c77d765eecd7f70c21758edb4aa73468958c62baabbdbe163a3d30ebeab2651307350787049b4f2a1f47df291e2e866a7f58209b2eed885303eaf8ac0fe4a683cd8d9ead97665b499e78c451e27f4bd86341b665859aa9beecf64d0d94dad156ef7dd2c11682b5d5557397e221cae2709a8b9db177a3b28decd7bba6b437876ba13d98af254728e333b6d565bba088}
\pessHexLine{cd74c5860aa18d6ff772315a22bac2f80d45f400e65c7d342e749845a92856f2566b53a5e6c364d8d3c94005efcf759340eb3c44e772d567a837a2e5bd0c9ed338ef76f17f1f2ebd853b5d3d40bed135cb01d8b1dfaeee629ffdf75f8c1927493816e594b1aae309babd3b01dd857e52e3dd9d7680c685e7e9ae493e953aaa95a3f4d95788e315eae4015049f0fd559fb42de7c62a978566690b1f0763cf1607}
\pessHexLine{403fdbe0efb5693b21f00e02ddf68db7c9e9651024df06a4f367782cd4cd597529b7a1edf6b01ca7f930731be3b346455718096ddc2995acb36c84c15d8bf8705ab9ec1929ec2bda771bbce10ddead4c5b3d07405e50de63bca07800e882c408bd05367780d6826cff1f20d9325b950d4c7d53d2dc143e5cf8f7e850f671dab9777c00b0c68dcfadc8edf76531978aed97cc08d4e1d5aad57b10d988efab1f1e}
\pessHexLine{db8b01baba475777e8ea3ba0abf970795296199f41a0d2cfe416c0f2cc05af3f0c2d73db10de9e09474063fdc908ebc1e131c3ed4146b8fd7fe9667b9b3bfbb1cbec616f646f8b70d7639bf6da12cb48c5d21fedd8ccd501ba94f86959ac6aab6ab487580e427e755d3a49bdcd733f30b528f4f0640de9c4ef377bd864fcca91391db5df5c290656f6c1a4d9218771f4cef7bce683d86f392e74dd0d8edd519f}
\pessHexLine{72ee5c769764640d9674ad0dbd6eb20177d1f930d547a6e6340ee8dc3d57346f37d8833eef92b22679256ba417ce1bb885931f63f951227285832a1245ac626164f774e12676ea46dcef8e5461a67be5796e15feded90d5e66a2b04c6cc46a5aea1526ab837534b1e0d3a25a1baa085afd4921640e712c8d58d770d9ada8e85a193eeddeda338969cfdda9764fa8b8bd444302f49136fd9befd8ffadbbb92147}
\pessHexLine{9610185d896d312e03c305349ae8b96319e8e6e66d67b878742470abd3ea8ff071e9f34bc7a3d1b5dc79cf6836fef3df5b6e76645d88411c3b27cd2d61c0f919fc04dfc01fdfd6b5bb7377da2db7ba4ec929df23dbdbd55fd848537d8fc48d70c351899231e5fc762a6a10013f2dce116a94aded6b25fad2c1d39c7b9443df8535dcc763b240144c5d4715b7801b0b5e97f94edfff97f9976d4ebb774ff09d6b}
\pessHexLine{f5a02d3815869947b086dbe4fe203215db44bd9c2e8103eb5c0dc47419e85454d29f966c0ba1931c97824dc866ee435505b2cf9ee63b355195cc15bfa5c793684002bbddd8689deaa9bf57f5c6766097b811b993039ffdb32039b743e48e6dc921decc303fa7dabd30c1565b55ee4461c7aa8c5fc8396b1fc0ffb15857d86d67d5546f91a942d47d3dbe4705dac6c7c3b131fd38ff3f504b0304140000000800}
\pessHexLine{000021000a726da2020f0000cd3a000028000000757073747265616d2f504553532f436f72655265736f75726365457865637574696f6e2e6c65616eed1bcb8edcc6f1ceafe8200793eb596a77a5c8caca32b2ab9562011e49d128b000614c70c89e2163bec426f721db80111886730b02073e19bef8907c41eef1dd1fb15f92aaea66b3c9e13cb4920105890c4b43767575bdba5edd4cf3b04eb86515f52c89}
\pessHexLine{0316a7455e56ecf1bdc9c4bd9b97fc0917795d06fce338ac22310475c233c13f8ef284dfcd456559bf7bcecf8b5cf02953c08207559c6796756df757d6afd9ddbcce2a1e327ece831a07583e6755c45990a745c22bcefcf04f7ec0b36a3700029808222e497c0a4025afea3283e9897fc6620158fca04a2e08410c7817bc647eb2c8cbb88ad2770483d1da4f00ba5cf05d5195353c97dc9a957e16442e7b5009}
\pessHexLine{5695b01a0b2204118a922c2891921079634599074042c9c588f1ac4e79e913dd7e165a02e410678b113ec0c209f3ab8aa7053288d40b9721d5459e5c64791a032573a0282fd98c27393100c84f0138ce2c5c7907085fc4999fecc09ba2ae58c2b345151116a0c407799ce565782de4411e02aba91f94b93824aa1beefcc40206e413ac84849dc555c685d84de279c56671c582b80cea18982f79eac7c00a68a9}
\pessHexLine{f0812f94f03cce780af277addd6b9695f92917058a68c928ee352ab4acbce019a80afe09d971bc7854a090f252c80139d32fcb0b9cde227a5c82f505d5bd0cb801291a06751c67c6d351a3d18ffc330363774c53333408f89e969a09fdfa2ed85c2e62e2a1c53ba9fc599cc4d5c57d6033063177df02d5f338e1bdb74f38b20288c410a6931864580551eff531d9e1711d2eb8da4e63504723df63d82aa1b02c}
\pessHexLine{b583d8ef79c6cb38b0ac53bf8cfd1990f0d93376c89e5e14fc0bf6fc3ed83ffc62cfa6ecf9090fe21021eebdc0e7cfe600f68c5d7efd3776f9d58f5f8052c1c281f5ba222c219f6bc3e64fea8cd927007fc24550c605adfc8ccd1d78d58ad87e2407ec67eca7efd8330746ef580cccb562e7027eb73a3675e792510b76a240e5f20d745763273131eda3cd88ca2d4a3450f0435584cf6c0eeb00164d910be696}
\pessHexLine{32bb806d0a0b49cceebe1be449120b18770098b1e76e90f842c401ec445bc21cb07701952b379a33b5701f02d96947225e5e57b81d57088670db1d119e38ae9ab34a161a9c9da008661780a53c63cf4d34a31e838a8ed1f6025333a6887c9eace06e8686063bf795d83b6e26dd623bcc7ee8576e922f0e98adecd00dfc3204cb00f1ee3b00d17d0deb5c7ef57747330e8365cea25880d3c0e7c83fe52c7a25d3}
\pessHexLine{f0c0337e0a7661af373d4789791d9427ad610ade9c459a1a2047217f454bdd449183464842661b6195a1b2cbbffcc8ae267825f1eda540c05902610901e04940fcf7599e41dc5d6bad23195b29e28fd847a05c37f50b0fa393f198c5c98896a037a24e4d007c440076ef1423522051f961e8bde4653e65b5c0b8618b08a2a9ed91557def90703c6053a6075e9a875ee0832aa2c819f27d14e657fb3d7bc27efe}
\pessHexLine{b631583b9ac0cf7d5a62229d0abc7a08ef26ec7dd657c1162e73c8a2ee65e1d31cfe724b244ae90838075e1f95212a0222470c41c30d5b62212c2d4a3f051b6144703491d481184c856d89cd43161af9028360a4a02c08ef12a9e4055f317b0e449e5fb03b1f307b5b5aefbda8e353b4667191a630d9dd1ff5ecff95311c388ed3bab746a5eb1df7eb68560268d33969844ec2dae4fb6562d999d389010d5a73}
\pessHexLine{4749f1af8b00a6d9f4fdfeb2d50790194292505dcdf29500369a773c67914831333eec7b224284a96bd6cd3e303be009c807e60e4c018a684e2ff4933cfe50fb5955a77fcce2795ea6933c39e5a53bf7e3047382e7d306f180d6709be4295ff886119912bab2213596d211b75e77a3a5e86906ad8da5d4d93c4fc2ae22376041ef5d40e6e9c573c1debffd019bc72538c6cfa5a71ccc794ef4e8602e028ed6d3}
\pessHexLine{10fd6dd7d2ec5916874a44a7b04d4e3bd1e55d9bd41e2d27b547bda4f6683a64d260f70d3e40810184d9cb167a04b689a9f0d008c8e7733014746657b32f90043b3c645049020aee8282a0d0c32cc9a48d0bc3ca8c016d64307d2dfddaaa7a585b6b6aca66c4456eba6547c298b997aa5c90ea3319e23f6710758985f59a27508cd70cd76771847330dca86863d067fab2462cda9bf59203a1e7c4d17458543a}
\pessHexLine{67dd2c2b7bd6240676843ff7686bce1a1f2f9dd3e5375f72f8eb1b4665bece6e6718c497c47cdc2ede24643b04ba854855a0eb67bcf88704b74a66fd8c6a3a247b854826ac1518269204233248b3e81cf5431c9febcc803d8fcea78ed3994a5519c1710dd78508106240a38d5ef892d4d86c495e885a16e0a7500d3bb82e516dc8c31fb22432178948590ca6c198e379901b1a4f79c665ba98d69044c293fc81}
\pessHexLine{6fc077a43ac109a47b1af246a9f4eb5f60036b973dca80977370a1415c997d9d38a3264cd3bf69bb59dd3eceee358b626fcee7734001392db31fe862088d14c56adfb8fedb5b7b376efe667f7f7fef0688ea60ffbdf7209fbf85f93cc04366bfd74cfa84ed1fb43b042b010f1dc91cff2e402325b3c7ecb88d4df06b4cf67f00538f71515d41c8f7c7da8a671798368369452f69d61db6076ffffdafc66a5e4e}
\pessHexLine{e5a334888260de27bcf6b1ac3e08136534408a27ea2098de96e03082eb5667395209ff0b767c5b4660ab3532aa007589e32590c2bf8444b4286139029313209a80aae58e4ffdf30fb95f5633ee43c174b0477fb0bf86da832aa2bc600b0c427ed3a3031f9305494d0da83a431ab910f33a910d3cea9f894f63ccbde49b9115f9023b667eca77d5fe85185ca059c0b0a06e5ed718966c6030c3d01e2d04ec942d}
\pessHexLine{b154f56c4873a1f452f108448c8a8275b40bd3437ba0011f06e06501c4c0fb597e3e29fc8c2156500a8cc39bc7795127b28d192a249315f98b1dbda8419e604898097fc26e48ef398823928d5580fc1037781706563e8d454cc11a68d9d15976e52f6086ce5ceefb699c5ca818eb3e85417b4eaf1e278a0d1005b04c0c3aeea99f34e1107b4ad44c91f0669a66e765c84b1e9e2002473f1ed163537ba0938cd1}
\pessHexLine{43c2de01470b9e151d54887907971ab0bbfdbb4788050cc7cdd50f222f769c16e57aca19f0be223fb4ab08cc29c20ccf36e4864eb3277b87124915939a853b2e860cf0181bbe84019cc813ee27ae785156cbe8d835d04c1bcb421dceadd794f01b97ef96d245a2c74874a79ab05718dc03daacdba076146e4cfdefb0add5a5663da0d06c2a46779a1e5292b2b451953b6d9ca4843dc2b76a4172a33d6a352015}
\pessHexLine{2888b5472e4dc2241e50450f35f818f73b840e740a3f3a30ed26062293b566a8ed28994e5b9dc678528e106dcb926385d097e581bbaf3701068acbafffaad9a1a64d6f866cca45042f93d3a86dd18d550c225a3ba4de196a078d4b3d132a171d192730590a49d6f7de4c36e83df51f098a35be2e1a63534e236acde070595adf63bc96defbfa0dfab9b3641f0d604383926d8ff6567d890cf2eb6dced4ac087c}
\pessHexLine{d97597cc95d86a4955423d48f22a0a55c8c05f63fd4bd5c1df3bbafbd497fa9133f8fae1f0ebc95296b812f1cfdf0ea350f16b78700cca730cb5b58aa45d8239a0e7cf445ece30346f96c496b44ed693aaa92037bea78b16d3ab3f5056ddb401daa1db0609802988fc6cc157b7209a6ac61bee29747a0658cc341d9d08f32233059c214583270b27867f183fd43b6dd0c175ca0c415987dc95987ba8bc5126b7}
\pessHexLine{66d7464e521e81e87355888984fa654ab7c10f7925e21cca9bc7b0fd218153ee19e3d3f86183b3d0542b78cf0435178869a7358308ddf7f906290fbae9f8bb2a0ba38cbfe7fd9b592886430581b0aa3c908581ecc1353648533bc00ab6e16a50b23d695158b07b449a058c6cbfdbbd32457b3f22aad5727f03a0101a75011da6d9546d40528b6c4862badcf7576aba925d9493461851650ab9ccc938a178440d}
\pessHexLine{c23f4a16485577cb23c63d13e3d831885803b7466212c372c740ed3a72dc58afcf06462bbcd740a2eb1e178d9bf3a171b32010a128653d3fb345bed851eab2475203452d22127f778f63407aa72b5fdc89599e657c012fe69552018a308324cd031fb324c05bdd0645a69da629d8c606b766a9eb4a3b4c502622895743fa944c352dd4e808a8999a190ba94c1b1a6948fad1651d1bcdb4ad4ed7e8b4ac7b76a6}
\pessHexLine{bb21746646583b4c69ff8dc74d9d23577daf878e147481faca27524a3c66b3fd75cfa4e4991f1ecd8c59cf57314a76dfc8c117a448a6ff3beb5c6de85e8e7255c1d364bce4e669a89fc2ea7c57212dbb07cbadd00d145738056cb786ded62b7dccc18a0cd974c0c52f4ae627ece676a4f602885173601856d1187dc6e59fbfdce473d773d3d2f2ca5c39a4d69b037d4cac6f9042f071daca22ab9bf00c9125b3}
\pessHexLine{f6ab1e069b92a566e2abbaf4a59d3444de885d6993d1dc0dd1b600b0ce11f1d0fa2a62c832ed970ebb6472e432cd31956b7b03d9fa162227147e518094a348c6076b4d4035c267f8dae1b3d373369d9e1148d7ecc92b07d4e19819ca983970c8879718794887d66f55a3f44df53215a598b221323c925a810e86c5d6bdd18193fa13aa4af27398f7d377ac7dd25753ba5704fe6b5a7ece15baa75b5c6e912b7f}
\pessHexLine{84776807023a360ce8220bdb0aae7b5d45dbb43e01febf696f6fda76eb12fa02c7ab354aeaede1b80a0cb4f403d9a6440a9ac33f57a2bbab6f5eac41dab9b5a3c958736d67e04ec99a3b3a826e18bc7dbe6ef862db267f629e07abab6243e207c9cae3fc4dea8732a8f2830845dc3a1bd40bba9b8d2641de6233195e0afb13d30917ea309c0691b4e06575d1d9c05a516fe7066e364a6b4f4352e95f461a928a}
\pessHexLine{c480d75d06e56a6e07bdd868e08ecbd4ea94b6ba7c85ff47ec7e9dd1ed0917b783071b61b4e421475b90389547f6f80506644c71c99bcf4186bf306178ae8be7b6cd7927c4ab90e773589dae7080f8b739f99f51cebbfaccb73595ffc103df6d0db1779869a7669b7187bdb1c34d3c88a3aef56b62d4fd7ae37e51b73d3f5bd3a097537bf7907e090f79151f6954e4afe32b3b97aa8cd252965778e5485ee898}
\pessHexLine{55f841d2e50fff80f923e68d30345efef04f9c219d044fd149e00a6a8aeca90d5ea518e44b9b7763bc2da3ba04bf3378d7cc03cab1c90a9ad2c0896e09ad138cbaf4b44961035f42c86ad006a2d43b47d7857dffa92e44910b355f4823986a92650bff0d5897e26aa9d1d4ddaec39da5c4ea14d283a52bb85448b122d454efb383d98866f842e481d146217fdf440fba8545a7cef8f11b5de4a9e81342d9b553}
\pessHexLine{1ffe957c8eae3ec7cb61ed47892b3cb6ba1df4f679ec2bbae1834677d7d87542a619dc3253188cf74688977b7373a8d6921ddeb1923d79476fcd6788ff01504b0304140000000800000021006e28869c5c0c00007733000025000000757073747265616d2f504553532f436f72655265736f757263655769647468732e6c65616ee55bdd8edcb615bed753b0e84534eb59d9dede79b3493d5e1b0892da0baf8b}
\pessHexLine{1830b60247a2465c4b94ac9f1d4fe200b90802f7ae2dd037f00bf4aaf77d803ec43e49cf21298ad248335a67dda0682ebc23893c3cbfdf393c64d22cac13e63879bd4c7840789a674545ce1e9f9f7b7fa05c3c67655617015b64b508cba151a74c94ec61b2ca0a5ec5e9192d68ca2a56948ef3fb57ec6d9e95ec82e869250b2a9e09c7b97bf81bf25b7296251b91a59c2664cdc32a2e4916912a668406550d2f}
\pessHexLine{574cb082562c244156309217d90a8803e187494296922142e143c80a7e05a3a2224be57c6065c505d583587818c27345b8c8ebca234f1930ca0a429d75568487726912b0a2e2110f60392232f8086ba679c2def26a435859f114bf44f24b555051c2cf14d6e4a2aca80898c34b52d6799e7078b9dc4836029a24acf09cc3bb8e23402b654e03a694f608046a54fbad94dd71b29c095206f027240bbe7a96a3f0}
\pessHexLine{1928527e50d368516c70ae7afc9a158225dff0a8e262d5123e2bc0a641f5580459081facf9e7155df204447a022b73d041f72d4c8c78c246adef5cd182d3258cf83e250fc8f54f7fffc171405258332552c77ec2fc3ccbeb84a2a1891bc2b0275c90945cfffc379c30236e8c2fafdfffc8e7e43eb9fef307025a84d7bc193a230f1c02ffc16bf97999bd3d6b49c2e413f80c234b567925c8074be2aa203471a3}
\pessHexLine{5a904be293932f082c730964f5c094a57e2df8152cd5b2bc667c154b9ec134925bba9bdfa35dfcd296df732427a99d8033c0d7985e3112e3e316e3659d367cbb3ed0bc84b5de1bbe25cf0ff42cf916169ccd4040b9e6535a79dfb1220342c405fe2fc921b93f2307b0f4e56c58fa8699f033640784e3e6151ab591c245f51b62dc48424809d14f498d12c8f5d33a4139f04f81fa242e950a2ae36cdd5a186961}
\pessHexLine{6064295b51e482bd853087353d194e246ecdb264105cec591401eb52b0212fe220ab31805b2a77446be14fb56a898f7d2bd9c4255f970416d75cc692cb46d4e5c60f68c9e033da3a26275255fffa2704fab204d68d364826920d7965939e135e31bf2a6a362749e5972c897c1e457e4493125ec93f3e15a11aa7dfd230f4d19a1792b2d4945ab0165196841ddee590624d5ee17cf646ab3e062795fe00a41495}
\pessHexLine{1220a982a54bf2f9f1179aa6d134b005909c15dfaa40a0cbf2a382412e34d122ca0a6e7765150031862d384f2ca77e00ffd5f6997982560f97e59ef052eab907b3dd7b9a849ca1c29c85e74da46d2fe40eb9c5cc727a6d018b947c0de98d57fc0ab0b3c70550fef86565fc75e454c2ec62a7d18b62ab2e63f45de52514d2d2c6004f9d6ad491dfb8a88a0c38f2e5939220430d8ec489a556d7c48b3274cb9d0e}
\pessHexLine{6e3fcd42c9c556441b7aa58e229140bec60282bcfa4a5468ee4730cf1799106c257536bb301a5e237f547a9b6166cb2bfa2cf4b01ec761863044c1f781debb1bf9e5bbe996ead255f9cd4087652515825e9a17f26590417d51d438d38adf2dfdba20af826585441d1dcad0b9d080ade45431f8914138ac752bad4634e5c9c60f790aa5a12e03e8d44240b196c31753cf3c91f4fe2838d65cde59820bc2f48aae}
\pessHexLine{c647bd808fb9411bc5d1292b8382e7ba8c90f6cf095099792dabc8464aee585940a5801c4ad40a7df51d896a283f4149d27cafb648cfe500ebc5859c25711834b9c4a98a260a80461d259464ebce7380e55f87725fe7050df9db5f4fdf8a589373a7ab7db2a1947c2a5d1f4165b25d1bda09e1a9493c63e39a3204eb984cc87a0cb334fcc22c8a6148dc6e8dfcacc0ed8658796d99ebeb2c80b8d6c610301dcf}
\pessHexLine{2068d8673b9c48c3651053b162b200416e7dfd5a4921cbc6a1ea3a946be8b10d32743dad43a84442ed2e81c28e07e978256c540016f977c0e2b23383ef5c9a37dc1b6fd6e2e17fef30b5c0fe845a625aa2826b3f97b6447471975e0531b7f420f7753560216833c3fad2d636b8308913c864ec8d35004a27655f775c7f335d80ba76716a1168143bf2ea9d8a4a40c82131210cbc52640171fffd0fd4257a87df}
\pessHexLine{8487c4192ce5757c767422957134a08e82455c28ca09e0fb23a9fc2f7de579af91da97feccb885e6d8aa521b967c9c7d610d2343a20e4dc494735e074177f2b89926186a92a95eef34d5a0b1ac977da85ceba477e33af7bf8995d2a81c8d9ae06ea2113e64010f996293438a1ec5d35b21ab3515db65b8d6f150313e0debac12c3aeee1b4fb73799c3a55b3c06761f03477bb899ced17e4870276302145963fb}
\pessHexLine{869b546e0a5647e5fa8478a2027ac726532b4e73d9994ba447ca3434216b1d0f42f72ef09a135d24834e7c5d2b0f713f6cead72d9c6445887b970dc4beeee5a1117491ec2e798515f3371caaf44596254d646a816a81adbb05af1e86a12c21bcdc22d319f46813243cf09ae580fb53d9d5a404d798d94109cf5ec2c40a681c10da18fe0090ec4f9d8f4dc47281fd420407c9ae095cc1ad427702c77332856355}
\pessHexLine{0fe3ce06a216f8e2711b2796c5a6909a4fd1e3dc5815ade0a534f771f1b97ac4fdb0f5a834a3df581e92d649e739cfd62d5dd9e9728f7a007202fa962de92282b9300136dd6dd2d468d0b78eb1cd9d29a2190e26bb8aee2e340060edbb3badc431b660176e35815f82c42f36393bf8817c1fc1ef973a817eb0dbc26deaf175077f814ee69ec2043b2fbd24d16070343d68af33bb33e499167451f070c53c6bc9}
\pessHexLine{3335879c02a46a91afdfff954056774ff5664275393d04121310031e3fc446cffdf6b231df96ae3747139fb780d70c7c81591a4f5d6cba5fe1894687ead00479ee316fbd3f8b9e08cbfbd5e3935a4808f0f0dcc30f5934c0ec885ff9ca377ada688e1f3c863f18ea4b0fbcd8eb1dd207071dc45de876932e9f0a53a60d1a147d7df149ddaa85dd53ab8d704016c699b0493b22e7852c97924052f025b7e89e7e}
\pessHexLine{73b660919c2b8a5b5dbca69653671e4553a5c2231615b21386de3cac7279f675cbcad663d7f6585d41f24e1182c0b2d89b0fd703a9f0171a46619a8bfd83c5acd7326034880de7d311781afeda9a1881ee81a8195676efe54ce1fa98704da3975b6d5efc3854bc6c33794b2c9a238ba938416873ca6282a40993c1050f067d4d6b6404efe30ed9467fed5f15422b280856c57173680561667eafaddf85e98960}
\pessHexLine{fc0d1a432a00cfca68596650855efffc17591be081cd3191cb90a363b3911d2b88b642e47f3a176d279f6e7aba214e6ea97d0f6acaa01f01ce6382ddbe61f87ccd369f205bdd32806a266f0f42ef90df4918c5bf5df054588d2dc3a11c730a734003f1ba1d7f96addb36c927c17e1dfa5bdcdbd0b8052e7b138692b433074774e7d938d285008526b2f7dfb69f93caafd6992ff7092c89a0e0b6a0c4b7c0c342}
\pessHexLine{8c61f8b8dfc287e920cb6ef9afa168d5cf68b937fba03e937677ba57a205f8821572b30fd238a6d9b8cfe99da6a7e9dc3d3c242ff04e8ebcd553e1a5218084438d71eafe11e125e8d2dc49025ce95c2692d0e534b56ead9a7900ccd9152b08837f36db179754fbcd8e078f1cdeedb72225659d7d6fdc8e8c7356628bc16ec5e1f9d5e7fd438f4f72b406ba84c0c62ed62f6e341a7a8d51fafe30c1235b281cbb}
\pessHexLine{9636e8eb839b01fd7bb8081a42d866822a50a451e57b6d917b33089123833b9de3dfdb5523525b98a31bcdc31d72641f8c9d10eb004b36dbd7be35dc0c9d92b246ca4c75a28dd88643ed63edb600ed9c5bde5454bd8e6ea5b4ec8d9d0e9a7252ad8f91700fe204a1cbd69402abced50e83380b53c436a8abee2f4060f842dfa9e8e2dac43cbeb754ef1e5bd8c7a25d358cad62e3c3b6224ea49d5026ed0bfa2a}
\pessHexLine{97c04f4733ebc8455fecb215a69c0046344aeab463bbea60fdfaa0b7ed57558219feba3fdcaab9b60b0ac83e96aada5cf41131649c6ae86e00ea0fde772ecea92f38a61bf9ca9bb466cca77ef6c342713130fb4e8318a6156e142f0fabedc1c77dfd1beaf272a4b6717b5d0f65e6e6fe1de056bc68059f02a2beae7dfc5e46de3dcdb1da8e4eeffea8942b67455a573b6e9062e03e7e53f32bef0c869a5b91cd}
\pessHexLine{bd51e399adc9439c84e63dd98ef49679f3c95c4f54aba81e31a0756e91c40b920a04adab2fc61e7d21e88dc5684d3b2046fb8ab6920df85d2b9bf9d874a486d43ddf293035025fb405952e7932bc16d1dcd4b6e2b58485635660f3599852ea5032a36e6777ea214dc5bf95ba889a4f08f2ea4eea4d8ba5bd8550ef76c873a64f524a4fc9a04a2a7d3e08ffe2fa33ef8a26130aa871da5a4fa7eae2955d9fec18}
\pessHexLine{fdb0337a3f1a8e5d7cc9f40f291678de7e06f6a8e2ffb0f8b36ef60cf8fa0dec7e13abb736bf81759de628d6be5f3832174f483b70a2b537e106553bc9dc5494fee1dc86678db33ea0db39d9abd27917a007b987d4c64438fa7f7bfc07504b030414000000080000002100026c2d58a6050000e719000028000000757073747265616d2f504553532f436f756e74656444696374696f6e617279436f73742e6c}
\pessHexLine{65616ee5594b6f234510becfaf286e9ee03889814b4210abcd4a4801b1222bb15264599d998a67c8bce86e3b1e1e120784e08a8438ee650ff00bb8c33fc92fa1aa7bc6f3f0f891ac0348ccc11e77575755577d55d5d58e537f1aa1e364d3ab28f4208cb3546a78feece262708689c227d12495a10ee2b3d0d3619a08993f4d95769c0f2f719ea50a47502c5568081ce760ff2df804e50441312f91f820fc2f84}
\pessHexLine{8789061fb525032f104ca203049ca337d5e8c30de68033114d854e25084d3f50e6e0a5712664a8d26400fb078e93881855460cad9e4fd36942abdb0ace6889b88a10be7e09c7f022cf70ef5bc751a8c769663488c5fc33f4ce30d301bc7b7878d89afb0885d45728b482e17b87fc388e8fd710f3d63e2793b018e8b1cec7f012ee7ef819eebe7f0d7ffd4a5fbfb834f67148f37662f9d5923900dfc0e5a80fb9}
\pessHexLine{82d30fa097ab3e1cba66744eaf9723333aaf8dc2f1b199caf9c5aca2717e22d47043d3a7c68af3fa685e8ee6c568784da48323b8fbe935cdd20b792129e6ec1ac94b9a3b356c15e96825bb0bfa9e514a0e8efaf43184b799b7f9cacdd7b0a4c448e136427ac5265d925209c93709716813a9c4d8721ca7539d4dd7f887accaf62bdd440e33b27a9d9ba6ed92954e0b6d7a17846b9e1eb4b0703d4dc843393bcd}
\pessHexLine{472ff4117a46fedc2d8c6d7ee5f4cb752bb664842bf64c98f8531b1b3435c104a588c2afc264c27ade92108380248c98bfa24885cb86fc3e74eb3532ebbc3451a41cb10e830a3595cc4a063f0f9563d71a5939b30c83bc12c68fe1972651be25d37e61c9317e39d672cadfa33abb2c0af538bc56f0fe8955762ca2c808580204e5920085bf0612e7346cdf024b73f7e377f33e943e1c1a1f9e3f003b76656f08}
\pessHexLine{7b704e683d7261ef31b034fc7f6129103384c0e4bca09ef4aab97c3197ff0318ac8dfdf947a181c97164a5e5b4c98fbf50a5319c4421d5b1ca8205c78dd4a63e71d1dd5c9e18c235fc36cb12e9ec982a110027e24184c9848a24a3ced68a5a4d5a6475cee871e8f37e7bd51a03f603182e48222668e86873be1a687183ccc1751a05a293d69769d6a49d75179388a285aa868dcf19978fc8140c5b4466e6f31d}
\pessHexLine{0acb85c6aea351c6645146f2f82aaf66c8ba9e44a1288ac626c8c8253528b1050bca316f657402698c13b19690f7b1205c242cdef256056c29032d196bbea272355172cf6453af5af2162eebcc6a41541fe680a9070a99445e474e17ae9963bd86f71bf668a0a5d78134d7ed17bbed5a6680d3bd6cf49ff1fc6e2bd57620d9a644bd2168863b000d5bb3133536dd2eb24b654456e2dc16810db8a9f1911bf9ac}
\pessHexLine{01528d4fbcc84a5d8c4a03af4e87dd02dc22a1ad5aba46b77269e981ae181b71eb15c49be99c66f9f9f7c287eb5ed963deb335fbd4367c3d53fb28461a8d9969bf9234c145037639ee18340d4b6ebb9637ebc84eab7e8c7d1b130228ac73b7dfea778ed637554bb630c82834ac756e2bfba9a35a3f55327b5845ea54a55595d6dd340c96fd6a130f7ba14c37eda2d438feb68fbbb6eeac3ac57a42a1aa2d6b9c}
\pessHexLine{60edd2f6c1745583d3d6bc0ff7dae8bdfb9cca518f5c4056fa744d11d9918f87dbf9d8b61a3b70c08360b233e96b91b683f6e7d1105a1567f3b3d5a264123321f1fe5d0a9f12ea377d83e79693df6a5d3811aacee661ae8a69b1324f2a53227b77af7ea3b7814e9f4829f23e88c1d1ddabdfa9009a0429cc2713946d8373b0bf0f2fcc75a6f034a4910f9aef1f6dc9241553e9a3ec9bfb507bcb28a2ea62d44b}
\pessHexLine{a328548c66da0e1b48a19ca16f2e3ccbf82eccf6b03cdcb6792d0d6f08ce256f6dcebf3588b5566f40d81275e3ecd1aa44236bf367ad4be2f23e9902562bd0b7a9d96b26d38914b13a81c40cec7b9c403dde50a8e81c116abdcadc8f9c4d5779e6a1c9746b7f55b9d4a60bb5f6d06b22c7123662a7fb84dcdd883a4b074a7bd6148f8519ce50b5e4d376adcad0db611c2da5a78278950b1afd5033bab7db7315}
\pessHexLine{08485965cdbf217f03504b0304140000000800000021003c28cfb5710b00004829000024000000757073747265616d2f504553532f436f756e74696e674175746f6d61746f6e2e6c65616ebd5acd6e23c711becf539411c020b3d4ec6a8fbb969db5b30b04489cc036ec83c050cd9926d9ebe10c353fa448f8602081e15c830439fa1220c913f8eebc899e245f55f7fc724851d23a095626a7bbababbefaafe1}
\pessHexLine{32098b487bab621a9980cc7295a439fd4ee58bc84cfd5fab5cf9bf3559ee7f8a6dab63bbde98d8ff58652638b0e90b15e458f47e75a96f5649a6c7e4f6651a0b49ec794fcfdef37e41af6f7450e46a1a690a9222ce4d3c27158754c4a98abfe66fb324a52996421d9e4d4d4eaac8932558f0bc2f169ab25ce5f8bb52812693d115f8a2eb2b9f5e6145af4033ce8aa5ce288935c969d0d6265fe8948a5588b319}
\pessHexLine{e18b67c9e0a654bf0583994f5fe874696215910a02bdca556c2f5031412008025a1f2749a4f16095ead00420e07b5741b25c99485f117f2898bc5eeb744b59319b999b339191d26443cad2527370a2d2546dcfa62af85a8774f5251848d2ab97de9505e14d9a2cafa8c88455404920847d2002365fc7102f550ca9b0076692640640746066cc142f2471b47de1414e72ec35f1c581408745aa296656695a9828}
\pessHexLine{14542852f1bc008714b14d30e0b86286f3848d20cfd2dd40d1342b62d12ae00a92348500b1ce32019be980c7a94e9f6666078c6724eaf6749ca7a0e0d36f720a13908a931c30ad56d11662a4cc4b66c42e4c1a14801bda51ac438098e54c3749f5728463a967425033b32d43aa52ec4995600e6206c23a9301121ba85e58fac3ebcf3fa7d0cc414e8cabdee37b674f3d2f56b01ab12adee97fe26cf355b9cbf3}
\pessHexLine{d4740a26e97336b3c135bda0db3fff7d482f2e484c906ebffbab18887cf8fd4af43090a56179f4339841eba4d53c7fa56bcf0bf58ca6d052b0f8524585a6c10c5b6be2f6508774b9e2117d036460f4171fd233f996254b380a7f877934a97f95a4d077873a47011ac85f966278e0aaeeb6d6bd97e3be8b9f9e9dd12730c348e70d0b03c948df982099a76ab5409c00533a1db1d98762bfe2306dbbf6099a6239}
\pessHexLine{365602eba92d3184293cb17c8aae1ce7874515a62fc723cbb399b90840e213315d5e8ec7a423f8a1930f37bea03cb3fbf184ff3768416bf97364f26c4803a6365320321cfa4b0503922f4ce8a71f87f4e4c93dc8e4695151e1cf8e88059ac3b186c102b1083e1514704e8e641c54d90dacfb5aff64d7b4c4392cd880c5fee940b6a1eba12097367918d7730beab38398b67cc172d30f293d39fd84a067bd21d6}
\pessHexLine{37b9b8244b574a31e0a7f8ce0bd7c3f2039c15575877f593d99b982360cd6bdb6bb1b2668999d2e57adcc7ea29071ca7acd5372605d21ccbe16910cad8706db52be9e525e7d904610d7f7265e20cfa84e45966d6daa9d625904abb9218eea95f0bc67fffe1962c484ecf2cc1a009d1a0c4e8b0ee87231c1c362da0563fe205051c254b562b5596ce522a10fbfcf311ff611a81ffdcc1f62ac80bb84194245f17}
\pessHexLine{abb3300516719d085fd25245f08ba5cdad92f3584d26a24ccd74b4adb0aad3f231b884ab7dc89a48edfb482b5bf484a4093c6244bb2e88efbfcfcf2ee899855322eea58b521c8de5fc84d1988c4a3a1331b172b172386bef2fc43aaacb1a2a88f42c672d9c6ee3ee30f8ddd107f63c73e91e1360cf0324e572bfe4e86ab1ce268ed5f2b1c828770e1afaa86c42f8c7faae27be3a2a8c4e0f131243df290f831d}
\pessHexLine{9d89dc07c3f427cea4138ecdae6a2a4d534a5783f2f7c6a7cff44aa3ce0ce9bad05c3c21a42341525575764cf488790ec05ec7a3f1302b770e99e9b2301189f78d92ada057ecc19e870efde74076e779ae6ab3c964a2af27918ee728c91ec1a865af13dd39ceec254c021fee3e36e02d0e02d7422a575e9eeb18a574647692ff4a1b80f61102a0e30c2d0e5dca45235b728c11665161e6f4c14bbb3c51512447}
\pessHexLine{b8ef20b9d32c4aff91f352cab4888c4438c7d844ad563a0edbcf6033632ba4e22660f10cc2d7eec277bb8573b720f655f244970d571d356bbe11981b3775225a9bb80afef13ae9b383f3cb0c99a1475d8fd188dc32b244c7a7e1ef8eb894d138fb6e50368b1128e0df790fc01216ee89ee61449f97367d81af47edbb0b5f3aeb3556914755208d518333fcd8354f5fa573fa54e53e5713d8bd275b38716dddc3}
\pessHexLine{e4bba62734e817920327a7194ecdcc7bb2f1b99f1c829525fb7a2dfb133a1fd22fa548b320b4cc44d06745a710aa1b90b0bce20af0dd47a3dbbffc939ed31fef52d1e921e87eb167a150f72da61cd2bfff1629a9dbcc8deea895d7470490e40ead27b476dfaca3ac9b59b4cea17bde32f6f6f3a9ed4bc0ffba725d5585cd666c64614704a54dd82447629ccb229ae49bc419aea3ce0b2a0c59c5f80f0d0046b3}
\pessHexLine{0bab1fd87eaab68c3ac53d30325acf3d925aef9744fb13dbe56efcd14926b5eb1a553736d6dc9459ae19151558afcace3a28ee2a33bc57f8ddbbcb2977aef3d7915e7e74281d8e9c52db9bab3c69addd56aa070ad5fedcd4edce2eaa62ef3e0d7d8f7ff4e6945ef7b041b9e30f151bd62f06dd545d5bc27ae8e7e034733edc28b19a7b845ebaa14b01c98226d164626636ead062274f7ffaf11ebc5bd7e6bcd7}
\pessHexLine{406b4c2a2fa9b59dbc19091a0549fbdaa3d9b6af8cb136f5f3fa6a2bb41ff7488ffa2248ebfc1eef501a430a65ccfe4ffc8b066fbffbdb81ccb5ab8c998da68d70d7651bcc8fba75fed8b63baf65249e14f9aac86520bc603f94e6dcbe0aa867d276e45e8fa51867e9723a906532c47d67600d36e5eeb2ffc64eb8f421fcc4a8373c24d920c37e4f7be6700440eb205ee9dc82e6522f27c96c52828ae506706d}
\pessHexLine{3428098222cd980890924691a7a9826988fdb9e1116ae3154b1f7c4139907d2c826ddc80d9e63026a54dde7eff27190decd9dee838dc15a6c994675c74fbc3bf7728b977b73ffc87972a20618915923e82c762c37ad033c3362f673e9af03f9cf324f4b08ef62cb70ebf7bf6ceecf02d427c47df7ce89f5b42ae6ee9eadb16d4888956a9f20a4cdb971b82d2c8bd86b22fc3b6e422f8d264764c91a43cc09d9a}
\pessHexLine{30d45034877bd39a875bb81e3911af5e5ef0877a763b72a3bdb208688ea6ec844926fdca0e57eaa9d3a43c582fd5435e240cfe3c6d8cfbea81ccb43fd99474ba59a514be91ef40b88eb16c11628a62177743f520bbb7867d281670a0dd671389977b38990d9dd21bec750736636e9abd6ab75ab3c9d3955a8e05b8cce1a6b9a459a9a05536debf59ae2a991627ad6c6efbe68abdb1bb56b89bb66cc4de316dde}
\pessHexLine{f73332d2a933ac0dc5fca2fc1d8c4a7a4655f20efe416de229ca3fa2f3bb9bc53baae17597f947b4885fd52dc89d2da26b2f9a9d84e8c7b511964a1df8b9e59b94f361340613fc5f0620729291f14dfc168f10d09f0fcb9ee39ea7aabc5222a0b8899a02dfa93cac7357214112f57f377fe12ac92caa73607dd7017785b465926a3e4d088d31ad613a21714eca28d441126aca13a91832b5d427545b1090d3d3}
\pessHexLine{faf1f582a1b755cdb530f868fa0a81e30598a18bbec76f8742ee826f3852bd1e2dc606f5af61ea8ccfea1d4cb7ada944a35228d3bb19365cdb058aa64c43d191550cff94454ab4b3a9e272cd6a25a53930cea432786b7f3743539d6f34d27e5387fcc6c052c651b9ae4f69358d9f25d91d4d68c878ce7d50ecbd47aece1ef5977dd8f3af132b3f76375cc02f196dc5657d6cd1f114290bf14f5f3b57e996bd2d}
\pessHexLine{a64b471ff4970aadbdacc49416c34e68c165f85bdfb91f06b6b4d8366aca3dc76adeb285e88bad7f0e0fd8facf5d830fc27eb65d2e87ae66b5646b61abfb9c259f284c297cabaf6a6b6103fad54bd5d78d9f37c9707666f2ac8e25456cf89d2aff684ade551bf989102b5c7e76d3b2531545329d9db89f7b3d6c86cc398bf9e0d2ab77cac39566ef746d5499e8b75499fb8889f14b8b1327b87dd335ab1a666a}
\pessHexLine{915276701a56c56f3bd474f92b9ff023501ba1ee9f485d6383546a0915d34c5ef9d7a1be9ae69c361b7e08774d0e52576ea47670847c848b1670bda81ce51c9f5a0d5c1f30b4efe7daf32b3791efd9da210e7958843a2ebb28cc7c08654796e7c03c2eb68427a9992f723985c03257c38a008f8051331cfaf9d7ff00504b0304140000000800000021002f5603a1970c0000552b000026000000757073747265}
\pessHexLine{616d2f504553532f436f756e74696e6742697441646469746976652e6c65616edd5acd8fdc4815bff75ff110177bd3e324c36d7607c82413b162921ded2022ed68d62ab7abbb2bf1d7baec6e779403120b0a9c100271428bd04a80c47defe1ce1f317f09efd5875deeb63b9dec22210e33dd7655bd7a5ff57b1fd5691ed7099f147594881988b4c8cb0a2ecfafae8287799d55225b3ce362b1ac783c99fcf89a}
\pessHexLine{37452ef90d98e992cf2a916793c9dda3ef4dbe0f0ff36c56f28ac35c343c3eaa589470284a9172884426619e97c0ca4854252b3720c522e3318e54472c8e45255634395f942c9593c9399b2d21ab535e8a194b20160b51c192496090888a97f8ae2e0a5e1e45c8660cebbc8c81e1973ce396b2c82abee0e544105729cf2ac5005f71dc1cf9211e8a84cd78009ff2b85692404aeac8a15a22159ea07848474930}
\pessHexLine{294a2e79b9e212078584384f99c880376c56259b007e862b66795a88045768c9899d4e82286f20e6b33c468e907cc991198e3cca8aa19a196a8d368d792671eb3c412e15bbf4725e27495f4fb384493925c9923a461bd1e85ae0cad966468629b96237ab184d978a15a2c4ea462442494eb470a1526c3039ba3b99642ce5b24085f4ed7f26aa0766dfc9242f780672861f319c89c527680156e5a5d403bd758f}
\pessHexLine{88b2ecbf3bcf5001b46d7f87bc71d63f22153c48167929aa65fa29cb5ee05e03238f45c44b3934f24434555d22b72c8a4abe824bed5570720a174256e0e9ff67799ec0bffe04b75f7eedfb9349cce7d6ffcec8a72478855d6849f8f8552dbefdf28f486e02764590b202bc799d410ca73f84154b6a0e5eac5ee3da3898cb8a36311c7d9c157585620f6f710aee9061c63c5946c9717fca37969f9e3070fbebdf}
\pessHexLine{ebd7ea2d3de16b64f6155cdf4c21240eefa9c7104e4e209ce2ebee1da3774c4e21a22f91a4114fccf1113d2803161c034fd0d5eef970a7e3034f6624356f09ee4caf8664f31ae9a890d4899c694d2aab042f45f10c6d6875d9d0eeed2631789c3c889f9167c541c2b305ce6d7cdfaa071ae907b24e35272f46b9c0a7d60645675bcd4c2b815dea55b962b931da2f092fd02bbd42ad4139f6b88af1b64b12020a}
\pessHexLine{dfdfe73771f7cc94de59707f4aff8f91da674ff29808901fad582914c8742c5c3fe59ff13287e2068f698a68d9bd409821cc41c0492def61b4cfc79d9319d88956e8a253d8290cfa28a930daa0907536cf9378885a4bcc5d8f2b244620c4f06403d7ca1d501d21fedde0102b0a7cddbe9de5d9a20c133eaf700ca11e058d21ec93785c670ad60342e6501198c236dd729e68ab22429f7f518bd5884ed4993c4c}
\pessHexLine{3178027ff3cb1d07d386772928195a02d6248573d6add52c6fa1f1c451af7e172e512a6408c0d26c155074c7898c6cbd9fecbac3bee52844e5eff33b7b8843cd0882e32076a118111dee930ec02c9bfdc012a8c37de0810145f314d5d64189d9c64c6a7d566436178861c133ca34c44b136225ac119b144a6622a1fd94b35def72366de5bd51d3515594ba204a8a25ae53f2cc98c4d0ec927d67c22de9c800b5}
\pessHexLine{a1091f7d78088929727343d9db91ca5f4cc274449a2ddb9408931d95e538d95397d5547591700c153a9b6199c2cc1433910030a5b0b637f35deb1f121b9480ddda41086a9459b701bbd96f593bad67df66ccba1d07538b5b53d071e8699d521232a5f3a9c60d238ed16388778dde8c9bfc3d776bf76b944af4663d301c24ecc2a9dcd9c78dc86a869e666843cb879a8751d750518f3a3613c8b67c4e1112ab00}
\pessHexLine{355085987dde1832e51aaeb7c0c10e69bf5330f3a05c80e7bd3d1370ec7e07de7c835e85bac7a4c0066e29e29aabd471d8074bd771e031e6e71c116a2057202cd7c3419d89553017494544098a54d6e2bd701dd2217b0aa583eca8204ca6c3f9812c29cdf400deac1c381ba51f88942df810b22b365c6d74985fb627863715d02799b52af1f0e4253ebdf9c6c4dbe546719347159542b75ffdbd99c212ff30a2}
\pessHexLine{de7ef50fa2621494f234549c04e88d66950ee7ce04ad409c51aa712c9004d67248d599439aa67cf547216e30b1dea3306d2b424e31edfddd2ef068cfd27ee50d6d8e02f8c1f18094869f01894a627248c581dca4296c88dde9a00d02a58490a6e9ec043656aeef503d234a58322c2411f5c9d85bd945e70bde1eb9fc7607356147981b6058b2f3761619647988053664011595da8e42896520b0d98c4b89105a}
\pessHexLine{5079276df1ad6a7eac770b56dada5b451fe7c09b2af280136f678e9d0d73f2118acc86dd82a1f387a7dbe494037af415163ed29d04af0704ee8e132777ef980af9176144eb8664ba6ceb9225d507f7e023920e1f68a0c0ecf46bb8d4e6f32a0d73f88ce3f4500558bdea0527c6d50655e1e9890eae19d446aeac4c0e04fa2e5a228754b65f5267e5274c2e03b3c7058b78827b5c02f28ddcfa50f5c0a8e9e7f7}
\pessHexLine{2e67d36edfe9eeb9e9bd220ea68080c64396a93864dc71b0ef1524c45428e6738731e40b95d587785f1f8cce5cd463a1b45e64214f8b6af3dddbeacd3f77acf51d6bff146e5fffaab5410f95d0019558a49a10f33f96246196574f786a504ae36783903ae9c1cd7ee0d513139ab8cf1e49e59a63cb12138d3888360a8392d6c44bf5a4b0e55ca5b23a056cdb7caa53a6ed066a9fad9ea33df5a6b9691a7a2ddc}
\pessHexLine{281a0a114662f9f3d6d82fa9cc5ee60293e1e7d676164b0eb26161cd07cfe16570dfc77fc7069d124ecab10a6cedacf232b5ec41a51799b9cbbd93e95b280b3ec335c5b6efb8344334a8614613fe1865b4c520ed80d16a5904f7838c872ff1a50e52620eca97917debcbaad3a45dbe0fe00efad8e95d99e7a0a941226f08301d1a63a2e06e0b6516c56d914bfa724c1c22ab241b35c0347f9ab1c09cef9d3c71}
\pessHexLine{88a91d58f8d61c19dcc9305ae62972607c730e73bebe64a29457baa13ce29257f0ef3f58bfd48ed83555cf44165cb035789f14aa74da11910af75db16d930b59b77b8f7ab261c0730f8f25fedc897e7d61c2bcae70d7107d40c40748a6cdb51a68fc0d4a80001bb15841acb70aee230cff0556a8eddbd77f03176b68ec74ebcd71db59f1b60cd08aa538f383b5c234f0648ed0b3a29cfcde16d63a2aec496c02}
\pessHexLine{21339170a00b4e96fb394d2506f6c53fa825d5bf24efa8b265ad73af113d5fec6a7a796582d915e9520dd2134a6dc6f555870a68d5a6e07850ca78a8d2a20078051f382b1fe32a2448036f5b7cd4061b55a49972c875455fadb5a4a578493cd17e176a8363f89c9c508feabb2694f2f52fa006f2254caae5b86b4f7196721cd583473f22c03a829a3efd2063d58348a24e688f0bbb072a1ee96a20386f48e9a8}
\pessHexLine{688c923cc84b0c355c99531b82de8e6faefbd97ff67103cfd8061f3ec7ddee924d8c831edb81bbf0039d6bec7a129effa07580fd1edd7aaf8ee24f8cd55d23ec2babb5315a223a8a9bb534a25cd7ad205cfb87088b6da077cf4dcbfb1e08bad80b4224093a34bab1d65ab431a7cf1c1de5cbfeeefbc7b852b994711db2ae7381f34cc474d531d6093d31d74cbb6d4e86c14fbb8fef5c77ac35b9c1eeb5a5e4de}
\pessHexLine{3b743c18223bbd5a16c930799f5eedabad46eb2be55b9e2375acaf5bbe5de3b56b647694dfafe16a82f36ca902ad77cf72b7cdb667aec7cc6d91dfeb54517b0bcdf2903a5c188c33be503712db5d5ab3461f1155e0208f91ecbd8e90feabc16b37b3b1d668e7085a8f3b0de01e514693c8a6988128bb0e5feb79fd5b3ddfe925b2119d5b87674185a53a1e35bd036d44b250d6d47a97e906b6ce75702bf8d56e}
\pessHexLine{9bd7f895f6fc8ed08863bd5bdfb7ed5aaeb7dceae096ee5ea75ab787ff04e9bd973ff57bbddac60a3db70ff068bb74d0151bb9df6b0eb98f6d5bf2b154edd79e0b6d6976aff3c47de741080f632c3831126633aeafccc66ec336c3b7bc1ac2dd946d8341b95f40da43a553800f60cbc17a41ae71ae8cadc2076e8eedf4cd01d337ddf456fbb28eb6b8f607ca5e073df64a680ece806ce6c4b52138761a2e4842}
\pessHexLine{57d40c6e7ffb57355cd472195291a39e12fa5d0d1d031b88c3348fd5b0131c35ad9e732b6d7799a835d28156728fd598447efb9300e5acfba3e40e110c9014c6efc0fd4957e89f37459ed1ef8a06fdefaa5565f76b9181f28e3ca1234489a76571f716389fcdea4260ed48a760d4f5b5ea0ec94fdbc3b02f33dd62a7f58c5edb3fa4ceff9ea67f8d656c5ef0b2eaafdce8959b3d2b57eecab68ddce8fefe52dd}
\pessHexLine{7d699f5f13854178e82e61baba6ab9d660132655d7ff7bcad01e5548a60e254fe6438ee0db75a601406b8a7c4d78451fa52ee8d0d7b1a45b309d139adf41184d7e68867cdd877a90a82613eec0903eafe8474dace490e56bd0e53c8f615ee6a9fa05976d4409c2b5f65724d47fdaadfedbded6bef2ffbf56fc8f140a5effe8d8d7589110279daf6f31bfbf02fd3fa93effd76bbf6d876a8dd72bfdf4011b6920}
\pessHexLine{bcdd0dbc6dfcd395992ebf4ca9859595bea2d307f72db01a26f91ab90ddd5b3d82c7d0292407a0d5f28453ddcd740dc7b378fc6792ff01504b030414000000080000002100012fbb0da80400005e0c000024000000757073747265616d2f504553532f436f756e74696e674269744272696467652e6c65616ead56cd6eec3414dee729ce0629a366a6e52eab3b5730a86cb85c908ad85443e4264ee219c74e63}
\pessHexLine{a793412c112a4b90102fd077600f6fd227e11c3bc924d36911826c12c7e7e73b7f9f5deab4913c08aae6568a044459e9dac2d757d7d78bcf74a3ac50f94ad84fd3545871cf4f8b95154bec4ab7d7951436083eb9e16da50d5f43276d7862855641a02baec024f84a6125f2af2a5e33ab6b13048a95dca019feccf5aa1669ce3bddc9e6954a748aef17d14ef109dbe13b9fcfe19b8283419f5049729a689e6522}
\pessHexLine{115c59138150296f116256eb122c4a4ace8c05237225508a290bb7c22e023252f3a4a90d394b792694a040a1645b6e9c66cdef796d98044c09a64258602ac5056a59762bf902e6e7016a8e11c025bc17e82f5c692de1afdfe1e9c7c7193cfdf42b7efcd6bd1f03801fe0661d410ccb7770e1960c2e2f8161001bfa27327cbfc5f5427295db82f0a8891f6650824bc3bdecf258962ddef8ed8b20c01fbae6e558}
\pessHexLine{3f6688117dc2046788564f0530834b0409130061877836f2bc746e2f9770bbc78c9715dc8c34d6a78148bdfb5748c20d6e6032f1aba0cf499e5e074a697a96c317d046506c4688b167be65b2e171a95308b9940388c47ff5b5c53f6dbfe7b1f4aa405a096d7f046fe03b5ace10d0d176eb01a166a3322dd3611fffb0aa927bf85c28c3edc234659c6895d75067123785b2b5c6788a0d2e0a864d5d484bc63af9}
\pessHexLine{929771cd54ce1718a913f2317f607661b9a119a3e062bbd371a57711a98f12806344f31a231c1f7f7b28037db658068acaed9dc1c743cfb4bd7517e012472d112987b04b013cfdfc08ed6c88fa761f27cce00416687422839b7ffe01f56e0a59673de258f218077458b2348db5e2716ed156d1ae1d1a1f73b13e6d4cda5e1b426c0a5df29ccd8e141d055db5c84af0e5f56a2ea945cfe13d7e0e71de35e29e61}
\pessHexLine{43223921a1108bec017f08240fa23d64a754e444421f34d5b4d6ad2819914fe4780afb128b5bf91fbaa6caf29cd7f31d17796191968cad85636510061ac353c7447da51c2b7ec1f731bf8b87e60adddf1767aa2fa60b755a50af78345fbd8f6e17abee02c3e8cd54814a3beaf1e95e381e46bf351b0d005279e3c3ecbce45ce1a123c5f77470b4b013b670dca98424d2f425eaa14583d7b513c25931c8b238f3}
\pessHexLine{0289ea9d0ba31f141a6a8ad80fe681cfde1ead1119b50b8d09ce56ec9a044f4b3ab084ddcf2636696048613c38074badd325c40c7b04a7fa86ead2edd25c9b355696e22cdadeae8befb470048702444375d69d22b539061dbb40a30997f522cfc9a6571cd18da38fd83449b29e84caef307be1d3c32f483f4f0f0f3de338f143cc119d540736d83c3fd3c64cedcf2e6c9ece133dffddc3e1d4bc18dacc3faf72}
\pessHexLine{ab7f260c7b48d0f161c6bc97f034efcec645c1cc4547a772e43ba797721474b8f6e01d8826c0f3076c71000ddd8bb0b1e97242cdb843a2d0d91c690cf09a0299b074b10292a10ef4893acd17ced43f31c5168eb8628bcbad63e823a6f8df69a44bc94026dbd304321cb0db199c1deb8453b373120ab346f96bd7737314f0196c3c479ef766fbd6a11a9ea4db4eb9edce1d3f264ead9f3d9fec299a17022ab63e}
\pessHexLine{d5a3b8c660c2d72869e650327fcc91109d8aa9b85f53c71441c0f146fbc2adfd6f504b030414000000080000002100f5724c385a080000c220000023000000757073747265616d2f504553532f436f756e74696e6742697453706c69742e6c65616ed55a4b8fe3c611beeb57d42508158fb8f6e6e6648278ac99c4f0643d5801f161a01014d9127b457573f998a1f694436038b72440e053601f16b003e49ebb}
\pessHexLine{fd4fe697a4aaba49517c489a6477e1000b8d4876d7f3abaf8aaddde8b088c56894148b58062037894e73b8b99ccddc8f75a172a9561732bf4865b8127d8ba64265e2a378a55399479bab228e47a35fdf8a32d1999883dd908920975a8d463a110ab200ff847021579f2522f5739d66a391f237224bfc407474cf9258e676ab79e6a7e9f6639ddaa59f8a548978aa37beb40b66b9bf90b8697b93eaa58cedbadf}
\pessHexLine{c95284cffd50964d597a834af30b5db29a8ef28fc250e6f24e0c4564e42f16a9b883a9dc8093a47a95fa1bf8106eccb7317c780e576856f5e802058419d8abb11b0bb5caa3d128144b48c9b45e218ec42bd290d462e1e14f7f27e103826fe51cde830f8ce050aed0b353055fcb0c175f681dc30f5fa19ad7e4c408aa25b7d2bdf3e3f94f9dc5163204820f5ac55bb8ddb3e38ca558efbc8d9fcca1c8306e205d}
\pessHexLine{995de7e3865d5785626c9c689f531adf4d085e5bd362c4cda7620b8e71b5922471fd5ede2e55a043fceb0afa22308d59778f351b4a34338f04e26c6372e321a60d187a330d0f5ffe519ec107f0f0e7d73699b5504ad5628ba64a95a71a247e1325e20e9ef91426cf0f432f16cb1c777b6dad0b997b0b0aeba92944e1d031808c7a0a7f1876b7b230f2d141bedc0bdd94b66594fb42783122a42b08f34c7685ee}
\pessHexLine{32c314030491af56e20844d930afd62b5ea23b07769cb373306cdb51c36a473b06f23a67592808e1fc57875484fb22c7635b1570ceae005706dcb22173bc91dec32dba465f9b353350248489ac08024484a79714ec688789442745ec53c578e2a517f8693f2c0c0816babca9d783b38789313035e5db44b846cc272a2988091b50b2a162778ccdd5a2b31623ead2e5bb4d915e225b3796529ded5b7566903adf}
\pessHexLine{79b8165b722d2bfa199519a0c7547618f7d6892fd1c1872fffdaaa8fb316edec2a04052356308dad52604872aa5ec9e473ec7215464a4249cd3de1095c13eeb8656c815ce9773ae1cc35537139ae41cf46e8e5953216b43c236b8efad684bf9f249851162acadc5b89fc32161b7ef4fdbf2d8407ac3a8316dfa31df36aa7e1b81710e1bfd29a7e44da9eddf692e4156aa9e390d31ae3428cf3ae9a6c93419c78}
\pessHexLine{141344d093c9047e2354219500664c114e0c1990805004d8ec99c231367e0e0838a4009c533052fa5ea413bd9ce4f71a82227761f2847bd4928606331a9cd8a02258db16c5ae3b117229f2e939b3ef9a16d0f335f3de101957706e8e2853c9c1f1d3ad6bede914818db573adef0d5f754a5e02ca769ecb5594f73f333dd520241639c4fabed10accac644732171bd3ef990fd7e0045a2c97329042e55dafc656}
\pessHexLine{58847a8f4b73065bd404e367824af07f41803fa8179c35b69817acdfd47282a17f1f7e09b6dd192845f35f806ded3833d66b112fa6a997b8a1d54e8759845887828615f7130ae87bc66bbc7c4297bbea3355525625627bd1db1a65eace647c2b17e81af9756c248873d382f893365ad834a692ddbebaf5550d0e0371c6fee36754b5b7ca452f3330ee38baa6a8acc9488b9b2959b2120a5f16628bfd16769dde}
\pessHexLine{7430a629e994104e0325b59ebdf2d45719bfc94cad80cb9785bc6b0b1fbbd9768304dde82d0d14721368b4acbafbd82117094606fd13a333ab665927a2af66169af1e533bc9e617e8e74683b9ba312a4b16e545a636bfd6006a8b033c177268b2a63684e631636944900c83cec28327c947396141fe1a0d961e35869620fc82ee28dac8f4c8777486c0c6567ee25a0057435b06f8f43a86c829dea9e2a0a06d4}
\pessHexLine{98f6f5f0c55f7005771dd3360d2203f71ee70ba998bd5dc6e770bd551a6a3c3b3438a24c9a1be98f5c2ebdd450fd82db9f0c056702cb1e518d0d394a6a90624a0fb4b93796ccf3d322dd68bb2d77f12f56f34cbe1255026c1c39e12d6076726fdc159b857827a81d6ec447d079e079e5fdc3177feb8cc1a7c7b762ae61da332e4b15c44528aea9a3b55ce82664906ff670bdf762cda9f04c0f7bab1931ebe9dd}
\pessHexLine{e12d26a5c9567541755757ee1a1cb69f37277e07dfa85e8954f74f6c43f1b69be18d38743a3dda11a6ef5cad76f92886a89a8d3b26922734e623187e6b281e575315313aeb67833c7eaf329ff39a9cfba3b287fe53bbf7a1a0b58d342f45171a3b50a0637c87c2f63ed9e80dcdcb0bec2f4124f0edcdcc563983516ee80e13302ca482dc5fc474c75721552da0fd05be2307c6155c928319e4fc141f6619fa14}
\pessHexLine{e356b20294c6e581c8b2894efd00e7473f5d15a43be3172ca51589295805f091209d26cf747c477cdecf065311e7fe1b65e9dd39f68554eeb58f20f92c3127261d82fde12bf81fda1a2ef9046d7ba695d824f976e84dac9360ab01e0e1ebef1e4f075d790f5fff730443e7f76ec6f1e7381ce43190a189389d5c7254b2135c315b186797658291500dd1349a9a049b15cf7db54628d433ddd0362bb59f501bed}
\pessHexLine{a6812f9cd6131efedf01ce9c72db7368d50b262b7be187b8e3fb7fe14e97d47e03f8e529be8d7ebb7fc6454fcfdbb79eeec6e66641ede2627cabb8fe5e183865480bb89d58edfdc7f03e2df9d180bac1b687a0bdcbfe318843f55689fa5ed0ef5877c2fbaf807f1cf48dd27824f0df44fc0ed7907d5035ab6e8db502e2291d16c92961c1da20b80f1529f78f7752a4d1d49e0eb1d44a005b830f8e9d95b356f8}
\pessHexLine{d9fee62b3a1e641be9f13111137070492672b750384cc88d4fbf4e34cf1dc6bcb7aeeea7ecfa3fc6f0047ece1a7a708f6077eb289e4007ffb7956f8eb34fa97c1b8c7758f98dbaa08907e3267e9cad92e1c68789bb3c2cb6809d61e58f012bc4d6437435e2b3fe06ddde90c2dffa59647ed6c28f4abb17f30bba376afc3c50c09d3d913422741014894482a1b3b4fd830e5c3a1a09bcd1ff3f03fe03504b0304}
\pessHexLine{140000000800000021004fad8814f4080000b31c00001e000000757073747265616d2f504553532f436f756e74696e67426f782e6c65616ec559cb6edcc815ddf32b6e904548a4c5c1642947c9c8b20c0499b18d7190c5088d5635bb28568b4dd27cc86c19b399090c671704c97a3601927c41f6f9147d49cead07c926bb25790263a067b3aaeee3dc53f7d1bdc9574d2abda259a62a22b529f2b2a657e7af5f}
\pessHexLine{87677993d52abb3acfa27c85bffbf63c9359254fd3abbc5475b2f95a64d77235daf795a893542dc367a216e197aaaac397f1f3ccf3beb8906d9157724e767f25a35ae558f9ece867decfe934aa1b9152d66c64a922fcb7cc5bba1169232b5a49982457b4dc529d482a4a598812af6bb1842fde1ff02c6feaa2a9a9de16925445826295a99af7c2e1a8a63c86c026632999a89b120a56ea4ad555487cdc68283d}
\pessHexLine{d9d6a588ea4aebb1b6500a2fa8943895f54688b49462b5a58da8b149a4ea166b5513c7aab576896c458588aec5155c503509960adbac494f28cb496a1d8281985194e42a9233ca4b8a4b592514e59b42a57ad5cba3a8292127836fda5a848880536a1cc0fe26e5f0d1a509cb251e4579b96234d85ed9c22f9c44003de12248228a64c552e1442c22197a479f795e2636b282e97297194ff3d6f3f242665445f8}
\pessHexLine{b3a2a7eaea65c1e6e765651676f63fd300ef67d73d7cf2c47259ca1b823af275d02a3a26a612ddfde9ef011d9f90aff0e439b030cb612ab3ab3a09e8eefd5ff5637bec42cde997f479e0792b19539d6b19ef2622bf25bfc54bd667d682c122abd334ce4163f2e326234527bfe1232a0841502b3d2ef3cd1f4183556773bb6bb69fd897e1f31cf44befbefbce885b52cb025bbafbf33f681950773cd8310a8678}
\pessHexLine{449dfebb1ffed5c241b660fe0b1fa42cdfd2c5ddfbbf5062d158c837f32736ec2a54d59775308300a217a20ed37a513551b450711c6e8a12c68557d2eda3478a0bee7ef8b7e7815c79293716dec58dc6e071206b733e0212df86b0d524586e715e1445ba353262276391c78bce687e01d7b0f5bfffa10a498a2e8c94b97904ea9739204df0dd6a83789370bb664636242c9800736a2a66afc6506a450649f60e}
\pessHexLine{21513308022c81466802cea72189b6da42e3f72a7a0db819275ad31434243c86e73c959b1ea2ce7be7ee800453d4d61d6a3d689d15f309062a5b73e6bf91fb2f373d6f325d18c2dff51bbfb0de75ccb18e18335ada2276fc3a11d89dc43b7776a0d06c029cf09a14fe357446c6601cc88ff2ecaa847e16a182def2ce9bc547e5108dcb241e0312fb3b77a6d5511a0569029a91d2d93e21d682bfb8a81ed1a9d9}
\pessHexLine{7ca4eb977c83f2aa6a482c455671a9ae4c057445f62d5230aa28aa90c8ae38e822dba202a18428544c19122a03273a0d12bd13a0e48efbcc5c010f962e6d0970f57b83083b75fea6513761242a07f46979a5579301d27aa143f93e1d1ddc82f539f61be31283a503ba83b46a964c22fc57c6a9e7dd08146e546a7a574084d670f1427e2341a9626eb2ba8b99e9159c31bef9fd2ae5125904c1a85e40beed2d36}
\pessHexLine{a230d777c59757030d59faf12b7401615c218ba2a66e10865e3568dd01a2a9c169fa611bfc512e31fc33acb067b1e3eefddf1e9560dce534278361fad0573dcfc0ce0b2d7d66619a8df330fc44228e6bb67f9a08b464cbfd473867c33db26baf9bbb75c2ef31b4eb8bc014bdd1f5b3855c2d65f908834aac7df3558e1e2f30cd488502eaef3791296176844d865b10abb466250cbc86ddb69abf97db3d3e9c50}
\pessHexLine{19b81bbddbfb529136dc5beaa6328f8f7450aa42462a460fcd59f4896efecc66ee8bd13e9a46bb42d306319a93fa6e577589aeb429259dc9b28600b9fa4814de26b294f0d4683b06c58dad4fd19115ee394a08df57bde5c4b9c33bacaad244c12efc58538e074e38c1260c28d27b94ce3823e876a6ef7d3b09c34c71bf15dfd2bbde0ae4abb3bd860cf29d9d3b1814ffd6242136de3c76f8d15968f0ba05624d}
\pessHexLine{86fc7dfda2d980a555efdb6d773bb971b3072076d631666184721f37b88a7a5b85e1852d35a742fdf2445f2bd7b69f36758e49075539e22704f66e501652e67afbba96459f28fcaa46b9d0d99e38fb89b4c24c5306c1c316b2e25dfb1c3e755eb332d7f60f2d65bcfc0380e9f6987bb1d7f94676fa4d97c070eb75faf5a771d395e8b4b67d227e23ceb6c77600b00bd89c2f6b01c774578f1eb29dd102df6024}
\pessHexLine{8bb3d96161626fc1e8426f9c486ebb9ee165a1fb27e335e7bd856cc1d38a931ec32f311b4ba7eab7aca40b4acfc779d762a02dd6c9e7fc46965bd4a69bdca416e201d80c9791283873b8ac04472ecf2e9ff0d09b499cd2736a4597fdc5bbecda093bdb9b8b7428bebbc5f58168f320e3f7ae18b4d4e4d26995fae21dd0aa43789f2adcc68a79d529335e284d011b040c20bc87636f59b8d86f0867edfb4dd92d}
\pessHexLine{71139d771ffeb9af8c4cf69de84c38bc095c5a0fa49507fdd496f943e2b83054dbcd26d4cde6e8a0de13ec707ea1e99edce0e7baa7fd8e4d0bf4a719bf5731b26d6a941ee30c7521da08d5a97d40375da60fb16d4f0db7c3f7647cebb2c1c40aff40db310643c75d05e1e75382c20ed70a1fb4d5ad7742d9781de59145c68343e3c21ecd1bbc3ca876571db8f7c1f64d83623b6916f58e996b84207f61faa09d}
\pessHexLine{47dc1fcd30a434722132b496434d8b7e7237f13d80e5aff63ad4cf507b87cc1d9776074c456b4cbaebeec2a4bcdecd30360466c3308d0e4cdeef07091c4b776ec22dd8ca3f8dbd03fe28f72fd5dabc6fda237d1fad3a93d5a7aa76483b3a07d0ff9742e0fac37572f6a3328da96f0686356058ff2430ac1fac18b669e8cbf30890f53e405cf936cc4bd2f9a0f1d8056bfd08b0d6c1f44d113f695c8b81ab654f}
\pessHexLine{e2997128591b91fbb317bf819dca5ade33bef9bafcb47b5288ab7b771fbe27351ba79ce15b2526b6d7a87ac70f4e52fa524d5210dfa0a4e5cc31ba8c5c41f83e4ac0dc57a647dcca5e2b5f4fc7f13da3af1bcd67da0313cd54ea8c3d49bdacdbd835e206bad9212f74486c5fd7d149f56c39f0ded2283887d3d9bc031d4b3f51f760686adb2cd610c211d0097b87a7136967e733c745d9caa8316d1c5bed3e03}
\pessHexLine{69aafec31dfd3109327c9aaa8aa38ae93a922b74b85ddb5aeacf2ae0baf9d002b960c45d370cbbb00dc3e8b9bed22cf4f0760bbafa8e16f9992e495d191bad772bd8d5ddbcf126b7e079325b0d67dcc1d4bd724e7de4cc7d080bd3b54f46fa6e4358da4f7ed8a4c9474eff03504b030414000000080000002100a031a5ed3e030000f709000024000000757073747265616d2f504553532f436f756e74696e67}
\pessHexLine{426f78417070656e642e6c65616eb596cf6ed43010c6ef7e8a411c48d46daa7244aa4441dd53852a55e2b28a226fe2dd181c7b719c6d722d08891b17c4b157780ede649f84b1e36c37c96e4b0fa8eabff18cfdf9f78dbd2e5456094656d55cf01478b152dac0d5c5f575f45655d270b97ca36a425ecf58bd52258bc167962c355c49424e8e9fc1733807c10dd35400ad6a2e38d50d647cc90dd0d58ac98c6560}
\pessHexLine{14509055c1344f316fae6a383e2144d282952b9ab2d1aae7ae921085bff6485a53cde95c3008e618ce4a780597bc34b0f9f223c418fe6bff2224630b2f02821aa3580c6d05a6e518987269f38fe0340cfd7837e5d111cce63146cf08c042abe23d153c1b0d0746b9a56b17c9a3351571881500818d479a89a493d0a6266b37511dfa8ca9427662737b1ba54a9610bca326122c518b4498a4acd214f288979726}
\pessHexLine{8441bae422c44d9a9c29cd0abfd1c4ebf997fd3a995dbe17e9b737c70de5219cc19eed21121f4eeeb924f6ab258e41891336fb81863d5d43bc3e1a74589b3032f423f371e4229726b71e374e7c4ed70c722bc8b159746c9271d1007fd39a5462db53a84aec2cdc6fab5fd0f261f93b145bfd9bbb5f988f3f7b2b4e60deb8053677bf434bce0606b21f2db3ce8f95e2d0bdf18ef7d6f7c3ba7b76b7266ddd6eac}
\pessHexLine{d70f427fc8f54e892567f93eaa22708c7756b7787a0a66bdc5e317818702b336c59dcc96a70b2b291a98d969275ee6a4ed892533178215789ea6321e427bc2e5e0740fa81d3a34f5561b26a02ecf8dcb0ff6ea5c7764715cdfc06cd7bf49ff18c7a46b168182b6774dd8797236f668c8c92fb2f9fa1d27f14cacbb89600b130fbc7b2a8fbe8d8770e4031c3851c46ae395754d13f7adfc4f1c7a3de1d7d07c99}
\pessHexLine{1b7ba7802ad892865b25b35cc4a30bb6b5ebb14bc2e119f2d873ea462701f7d23cd63e83e5fcd67ac426d06fab8ef26e07f8024f633fe3e62063ec8327f69b3bc9f6d9708cd070868cebf6295102d50cf09981cf0b7c3708ac394995d21997d430c05780a62e2fb2ef067b47b34f15c7dd30898f87dee7c99f9fbdeb79f3edf3de4ff59b9c6946ec7538ad647b5e47cd1b9de2f74b4ce2726db39c2d230b2730}
\pessHexLine{74102becd942bfd6edcc575a65b6e17d71726025df0c07872d59dba96ee2ade0dd7eec4a08b1131c7854fd05504b0304140000000800000021008b13bd7925090000431d00001f000000757073747265616d2f504553532f436f756e74696e67436f73742e6c65616ec559cd6ee4c611bef3292a08607076a9d16ae38d01ad3788d7d19efcb3c81a0e606130db43f6681ae6b0a9eee68c24c737c3488e0910e4}
\pessHexLine{e84b0ec913f8eebc899e2455d54db2c9995929eb0d22403354b3aaebffabead65a174d2993ba59942a07b5aeb571f0f2ecd5abe9c7baa99caa2eceaa5c17f89d24bf3d9757b5b6720681dccadc295d25c9f1d12f925fc2d995cc1b270b706251caa35c57d699864940540514d2ef045b6dbe4e922f56121493ac65456cb5d1b92c1a232d2c64a9b760a46b4c050bed56e0905ae4ae11252edba674bca5f07be5}
\pessHexLine{a4ab3453f808ac134e8233a2b28a2467802fd6aa423e27adcba012b829fe95eb752d8cb2ba3a1645c1b4c7896d16c89a7b46618cb84669a238de1ae56406da40a9ac83ce345c5016742541d7d208e29b021aa64cb2504487c44860258a42bd4e23c52c1b1034b7b0121bc946a28fd1b7ca95d7e4908d2c92a5aa503a6c55e15696b7efd90a0d9546412b612ed04115b1a33a183934b114d54523705d56e8e3a0}
\pessHexLine{9e77fceb0773ddb8ba71af49a836726d4115c4b7bca6153b8a0d664629e95978ddb7cac7242137aab20d3adbb45457b238f27f73cca50151921fafa1b148ba6011f8ae423156971b0c5d72749c2495584b5b8b5c0e53f063746392a0872bb0397e15f05c5d7cce0ed7c6fa1703868f1aa7d7f872b4fc3b75a19c3d94de1bcc06d6f99b4b3885dbeffef62d25f611e6d452780bbbd801ca5e6a833eab74309ccc}
\pessHexLine{7b8af958aa4d9c7ebcee33a44b52b4b4904b7ef30774235907a9c17c3f85dfe3e7e5041f3eaf993b7da12a5ab8fdfeafa411fcfbeff49500fc1125e39ecf7e03e9a30c1e4d78c9ea35fa931771bb733bcbe064922421c02c30447d242fb53b225109dc1390305693b8ec647a02cf608136e6ab2f45d94848974d051b124c7237b3096a718a24d7b8452e2c16b4850f9fe2db65395287caf7672af3186efffc0f}
\pessHexLine{38f10207e22c662d9cc73c331fd22fb67a07286c064d0d0ee3892f43ac7cf432ce6a72770b145d0cb120cc751f44879abf72b26633768d0ac13c8d42895aa365a54438230376ecc32d2de65f69e524d02d0ed361b932592a30420f61313d41d5d13ff4489fbf8a928135efb2e19e8afb200c8d1e24455ac92b479cbc3ac114ecf2c00763c08b60ecc9b338376763257d8ebc0b157daa3ce97462d05d759ef792}
\pessHexLine{76ddeec91607c85aafb381ba42dc1e5a39c37758981722e41e613cbd878d6c1b088128774e5de5f2298323f6568d59570b8b604bddc7f23203b9caa90bea6d0f257a7b9f240c0f3ba947ea28c925fb25eb34d5cb17d55e2f727a05fae95ad4f0d2e862baa458a6b77ffa0b74a1c8da5d3107a68f27987d8fe1012a11d5bfdede23ffdac28f2cf48a70be0dd2ad0baba86b8c423005297049a1321a14ac548894}
\pessHexLine{4060e8f79c6163a2c96450157ed3db1ffea932e4bbfde15f43ddef4acbc39afb34fc80fc314a4572dfd88f079379c2db10f53c227fe2e30af4b7956e6a9bf5bc9473fcf2306d614e401d9556bbe3308723761e77b276c35c9862de546ac32beeba967e09c7940cecba29e7f2728e5f33100e2d7a93bfbd87ec8a4ae9fe5687548a9c88b8cf1536f1257686338f01db2c711221be30aec8763ead8de459d3da76}
\pessHexLine{1aed101e474ea12aa42171b556dc05b0db038e735db98599a72f3991e7b276adf2dcad9f6b5d52c57d42f362da6608bd49bb22f4ef7cba4ce2de7e3ee3269e0eaad1070fd7d5128240c6840a7b9f44a4c22920434efc0895463ba1523874121bfbdad77b4e593736226ce96c446818f206099c4f4fa62781244d0db5185e2239f4f078420bd46d0c7fc6034810d955fd41b7a5ce8e5dd7d5d341bd3d2284d7fd}
\pessHexLine{725761aa2ac261c4f984f063942a796ec1c984fea4540766532b5af75d6b24336ba564118865c8311b40bc32320c870cf1e1c880b9e5b18666c54a0a4398bec00cd3cbfe106139e7fc8842a9d966dfd8931e83deb51f7b7c72765acaea028b87caac2dbc87d1fabdbcbbd78bb37d0e0f99e5d1b04dbf16a6de18fb2e2b230cdb891bb92268cea8360b3c158602c77fd4ba0b607b7259eab22408114051c360d6}
\pessHexLine{02cd4647533be6a30e63457ffce1d911cdc1df7060f5a33236cc16409a0a57bebe0f7eb07ebb181223072ff48cd4d9e9bb9da099d4ef3640980ce608d719dc30d4c498f2de7bb4f80c1e7974e153052212630c9d3a321a2469933915fd3c6b37e3be927a8a9301fcf8418f9e098d3bb111d29472e976065b661a8e62f483badec087cc82254f3a86170078e8cbf15cda72b489e87fa2339357927720907a7f12}
\pessHexLine{11b1bd9b5ebd111c8e62d7e30c379a0ddc0cd80821794e4abd42e8829f7e4488f4e0d829f0a455809cbcc71a9a31ff1fc6a43770141c3d396017ab76c0ac5f47e0ef45bd25f6a7accfe9b06386e9a11ffe515b3e5b7518f766f32cdcf89ee1c95e18bdde43b21fe12e6485505daa1b42f28ef49e5d2578d21f55bbf924e9021b33fb25de80cb81c907e18cf06e686f1619363a6145dc75a9dc5c2d6db4f6d38f}
\pessHexLine{41b7be90fae33475b903a49c0a434a86d3cffa4b92c1a5a0cef3c658c25201978d34d7a73432ae2954566e107a46fd50d25d8ddced8621b5dea619feef126b5f13c523f8cf4927efd6a1ecd9db27d8a1edee4e39df9ecbe181f8005adf91a2873af29db989ddf7f410d20f0132923eb80b7a1a8ee543aefd88391a4ad0cb7be17e64ecf0ea694c3896be6bda2eec0f2d2b3a59efc41646fbf48d2d78326e04f4}
\pessHexLine{d3ab71c0c6e86eb50e77ab70fe99fc4ae299bc8e8666ba2f97c5e07adde247b8fbb0621d5d801c2d6806f3539785d774a613463e57d5eb6ecc0a6bfd9c55f80be0b6dcfde7cb922e9ceb09a301befbea538d47443abbbdf4fc056e0af5ceadc9de5354f7cf8674a1af08652c78a1edf51d9f4778b03fbb6cd406dac900019aef56be8156c967e129f3e1216174beca88dbf0b0449394ba91edab13ba6efbb63d}
\pessHexLine{7ec507afe088aef9fe777ef090377666d8c3f816dabbbf7b31baf91bf167114b363a19ce7635f7d8fe6ef50e17c7ef23446347f9c4437478fd000383a354f8de79fdb0bd6fee6e6ea264686f86ba54a8e9654dfaed490ab385f37679ee81d0df9c0caf634666109aec39b43883ca188b42e91f79dc639780add45cfb068bcadafee019fae951e84e0b3cb81483c61a841673660e7651dd8d6ae3ee0eb9a72e70}
\pessHexLine{9f6970033f7396d383cfefb6850648f96010a59e77d053c345d38e3bfd813b1e13de429f249178badbfdc7d47f00504b030414000000080000002100d06e65c12c100000b843000021000000757073747265616d2f504553532f436f756e74696e674379636c69632e6c65616ecd5c4b8fdcc611bef35774100499597169c9c7953789565e630d2bb610590ee0c584e00c7b86b438e40cc95971e4180810c170}
\pessHexLine{6e41e02047e76020c92ff0ddb9dbff41bf2455d50f76f331e43e0ce41079d96c565757557ff5eac93a0b77097736bb79122f58bcde6479c99e9e3f7be63dce766919a7abb3b87c148671195f1d9e96558f361b9e869d93f60b18fa1d0f778b32ce52c7f9cd25af3659c1674cce2eb87cf3d6f1cf9c9fb32771c9f3206173a01ef290e57c93f382a765807c146c99e56c41445918afe2926df26c9507ebc271ce}
\pessHexLine{af78be67590ec32952807ff3fdf12609169c2d32be5cc68b1808b1b840aa381cb2f99ec565c1121e14254bb334e52b5ac88145e370c73df671c4617ab14b70af2c4e4bbee2394be265c9a2a06045fc8a6b66815a09d3d3dd7a0e73b2a5c3d345462f7091325ec306b62e1009390a0c984980e1a5fa88e7f1021817fb229a85e73c4a614b21ed8505bb2a4e62fc6b7bbc468e360997d36153016901560309837c}
\pessHexLine{6220ee39c76f394e1ac0c21b1483a538a11bc7c9e033562ce03f213b8b571f6d4001659617e285f5c9bbb856618f9de31e51364dab30bf0ff27cff38cb79a75598834f83108939ce5590c7c11cf6f7f9969db037affffe05bbfc907fcaf38c6d678e13f2254b83f229aaf103be87294f6250e18406d876cade7cf93731749665093d010d87b13fb2cb99cb7c76fa2b769f1e7d7672c27c1786ebb100c782c265}
\pessHexLine{73fc635ee09b49bc84475055ca02ef6def0a34c59382b3fb5376cf6205ac625e680e91071c9d8442768a519bdde9944d2afd12389d8a4db393536088267bafe2cdefe3326293e52e6521ab902973dd904d84bd9de13aa197f07405d32ba02dd7ae8aa957ecd6823732e1115cc13b50269b189af584714ab2538b5763cb92f6a4cc886c35150bdb477a9885935e58f29e8ac32f561674bc75b05122020185f573}
\pessHexLine{405a0cbc072efe2b34888c7f0b8b4c6b993ce157a0d7316c893de3e17e22442d3fb9c71e380e180ad8fbdad4904f6203ca2d6b0539cf8dc5d0646101d8136b689866bdf9cbb7b57a8fd89698d8c36c001679a242b6e2290269fc0a8f267df6128c87ac3b8d1314450140cd2e0dfa337abbc852c012b4e2388269c4c4222800ba4c2a437434a5b9383e34c4003241e351891c03753826e6f00287a566fca494ef}
\pessHexLine{e4daec9d8772a92c05d434d7734960de3280e3e8f3ad5fe63b0e285b729f865c4988d19078f90a70c407a87149e052963e323ca385d2041117b76a2a521ab6d6e3754fb45268e3805442a52d3bea51ad7869e9b73aa05db9985bd337f41cb2b0ade7eaa096253d4bc9157ed3507288bcb7adbf17a53a2da45216626b5eefc90446521ffd23c701eae4a3de7a6d0b3403b0a1eb83190b4a7624a71aa6f0d6f131}
\pessHexLine{c50340ee655cf02692613cb0c9927d9aade3207119b8d108e280320ad2dabd1f93fe5cb6dd652585237990ae20ce0047ad2c0d5168bc8d8dc267da0b21beb239f68e89761d16271431975ab44dbf8dec6a3e3aebfb409be87c18941e047b7eb6f453eee3996313e1c3bd14f987af76e9324b42c15acd8fc37a4ea036a605066cd743d24907949eb04f7f9b85182f9c323bc8f15e18b3ee065fdd8e25ee0a73fb}
\pessHexLine{683771b80da7435400490131ba6050eae0462838e98441531df2c43426dc1d1cd6f45d2610e9438adb112eb2ca76873787c991ebf420e9ed500f8f1fea881c9d06be91fc3096bfb46c83d4addef12a5894c8f12a7f94af6af0b1ce4e0fd0437cf4fd77601704ef1078015a96466c0fbad5c66603ac2f616d3834232e7ba34699329e496a0d1497a06900420b51b5194af41ab95263a13679c7d2b8f650f03f94}
\pessHexLine{3be477306cfaad55ee277c59d27928417821f36d12efed523a25de225b6f7c22e0b226dd7c997405e6e7db5d7c3556d6031e08e29b3ff74be9fd74b32b89428f2a28bc37a9d3de9bd37d7b4dafd8afd74e9f2949cf75a7fe55d1ec92a38230b42be535d18c5abb529cf9a0cb3ee637ca8b5dcf01f69b694d6f64ba24fcd2a944836ecf8a536fe53a07f975d95d652fd75faa27c1e9c9561ad1e6f596abb19bf2}
\pessHexLine{9c45a6121b23c731721b0bf68d4cc772e30d8b4a6e5ca5386c599a6ecfc94667d71b0bf419d0753cfe10676e43122eb3539c1b0600b75d76381eb8fe0ab60dda89505f30211363f8aa155d980189697266f8d0835b7d51c46454394b5946238ce8b1ec17e3ac7a3ccaf70afec5013b1ff409133b396b183fcaf2d0ba6eb77b737b8eb9f6fa2aa1d545f3357605829ce15ee2820ad3b212aeead449a3406f56c4}
\pessHexLine{db59aca277a71a68c9ea50d250e7a88d4c96b217f2b22885f7d3cfb011012acb76258423b0ed2498f304c12548d1a7a9f771da784d12cee18d30675e2d785158a228b33248ce69dce7a4facf1fb133f69c7d02cc7fbcdff0a32f20560349c29fecd1acfefb4c9c94cb77f9220eb11a7ebea5f7e6f359e3f979e3f9134163b284b51e5121fc39887b85e2a6a74fe0898b7710a49dc1d38fafe1f1b97e19d1b30e}
\pessHexLine{256b49fdf85a146d261184976bb4d9affec42a97ad902059357c09eb56542d358400334eade765a3ea10e1b310a41faf8315c712022eb2a32ecc84e62fc5364ed96aca4060052fbd5d0ab2e55eac5944de893b4d9ac8e17eea2f3c31c6812993ce897e142ce020f251ec72459e7bf5838cbc0389cf6221d7dce68ced0a643f92a5a48f545fa78857291c25d1aa8ad305d80c1c59d1ecc23397a5dce8fd343a45}
\pessHexLine{646918beab36d1fb69496918846d1a471aad1071fce8f1bfffa029b233821eec52f83db3f5317721a63a626fb33fc08844e229be6fad1950ef43197ef3b5cee03467fdd59a2ed214d76384fa34cf426f099f9cf655683ae34a043d3b70239f2e1577d95c5229acf6502414743b71746097d255dd6a979286d89f7ab24f093e6ad60c77dda6aae42e896b5395f678602be4d48c7d083aaded481c80f561d8e4f8}
\pessHexLine{543532b5d18c4d45ba2443a454f2c1269092ecb8956e1c61ebae6d0b82ebe1bc43d73cd5127022809c190af12d1532fd78b9f42018c32d3f94415f04c7a4c9f5a8589ff631ebb2cc91f94b50122343257998f24bd85b656ac7b62ddb2e14491df01a55c39b6fd4158cb8a2be2f1e74d048bd5f44b38d68044b24dbb20bd170d35866a197a810b42c666b8590930b76cc1e4c3d6ad9cb07d9f70b762b445c1eaa}
\pessHexLine{86e270bc62f033ae3dd91919b27bf7d8a5b555d8a991a635191b5d0233f8bb5631ac2509b9d0c55467fbfd6531dc0cc975a60fa191b13449bb239932321771c541e42e5d0d1c7c8473e15ad6e3f6b9a1998cac6b1bf105a24054c82698d324a58fd6e2173c59327f8a1f347396efbf33b63d1da84935ac6d6489add6e524ba90fd950bed41864a6f7044208cc10f4616e10e9880b88d406ca38ec2c7a20e2706}
\pessHexLine{72be4c4048109dc5a97c81322c76734c0b21de4e173c0117b267d99aafd0a73ca0bee7c554d4eae03f651ea4a2e33799745f32f2287e0e0033403a87b6ad0eb84193d91fc82262df11d3bb96cc751c4adaf7f85262a71ac56e47643f8622ed7263c39c14df0c16b1ca8dde03b2d44ad4f21a47f4d2a6e2f616265d36ac18b70372f43c718625b5998884c52bf43918ee8a1b4db0e8222839646c5c24a21c0f27}
\pessHexLine{3c854c5dab9230d1483b457a2796c1d8653e02a245616b6fd5b6ac9826a85d66353a98d1d5af00253f178bc05ffba246d3c18f037492f786e7cd89fd36ec0e178aac0a90941b6edb28f98851c33199002b8244c3455b30358944b6551beee056da1e11822b61b410f5454629baa3638dcb8929042e880232b621d8a93bdbd4c95673dfa1e4c60a11e0a32812f0e12765a743b895a49bb536350e0e8cda3a869b}
\pessHexLine{abab6efa91dc1ce22a46a3b3ba17658a4efab79efc44b5ffc8f125c6f588ce24c0175e51868896d314dfcea616c1da930a49cfea6a932a2169c8d1452479a0b1f4447e3611172a61f80a66c97b9f72870c9cbd75f25b403eaef477c7a87cb83c78c0b70ee1b872617a1a218b510a9be249b949edb0d39fb9ac1dafd9d88a4607d14f479d57db7b0b25b6b41f11ed37fc0e7d80db9174c5eb66115b31d7d68834}
\pessHexLine{b0738acfa8ea222b480c0b95b955bc6cda1b9777580fdb932477bb78cd2c7b4d6e6a2cb53958e40e9b860cdfdac5483ad8fdd63715fdc054de78c47a50aa3a81e29ce02d6a6a40a3b38d1eca1819e0c3cb96809a7e9c7e46b9f2b423da7a51976a6931a145881f17392f390b56ab1cef6473a5cc247b098a13e0adea63d8dd8e1371cffa389032ec8c0e7a74ea0baae3352b63037c6cdfa21241add4f7029603}
\pessHexLine{9323250b9d5893a7b0eb235b8bb2e0dea5c3c9d08daa2946f9df76d9c6cd4dcd76af1b65d0380eee103891ff723204e34297d8e843e177a7a05c89467d07ab36834d9d692184f0d0d293ba1b6709675834e203eb061b3165c04600c646b5572ab488da6bb33542bdb0385d243bf242c87147c95f2a51f1cdb7636f52dca5297482049ee5318e0d6f971fe8a6d47691f092891601f8c12dd5974543868af4b0da}
\pessHexLine{15d2bac230abaec2a79ff5f514345d66824a3077ea3ad69555f9c4c528865393c44519e0c6e355a95d8d2accfff8dad59ff8905d3cc6be25593104f971f1a4ec7d3da7d7ba8a7f85d1df9e5a0b62c51e64b5b3636c48c0eef59d9d0afe5a447807f470f30a02df46dfeb176c5bd7a0640b4c9e30da80621e0cd7b5ba7146182f47fe3f60f027b5d69f1816a97e7ad8bb185e8ed4146074d34009ba791c451db5}
\pessHexLine{067f936d405554cfbe5d04229b8bde22c8c30302185310aa2106bd984d78b8996b04a86fbefcabf5b9df2cceb4a312d7fe00cb518da1659cd67e04e172bd4ba88b28dabe5465ce33449edba709b714e3b0818bd2db2181509d0a6cdd7b205d1afd1e0ef6beab23de6315f12eb204a2743426298202ce05406d081b07e756b6fdde268873cbc5c90ffd9ad42da5b8bfb51c251ea5d8e0ade0c8ff93edd518df1e}
\pessHexLine{a23e949c55c3f59a21127b75fe94cd59091e31dbf566cfde7cf52fa77975b78970934ea2c6f9bcf6c7fb8687dfd075c511f6a7e6efc7cdaf21b4ea84d0467e007ce80ff6e33e68d4c33615e4a5906a0ab74c9edb474ec4f55801c01510af63152cff1d4eba4138a78373f646642302866686e4d497a2a28ac423ca4f64bef2cf685fffd80275826b93edec55b8451d6d3c03c36861de94a0d881036672f6e69b}
\pessHexLine{7fd77e471f6f5f63c3b5236fe4348a5df66bffcd37ffd1ecaf2dfd190b11e4641d328c62c7fab158dd86e9ca50654c04cbaf1b97330ec747ae3a88f007198b0ef91675114bffc8b7fedd6dc4e35504f2c5dfe2a6fa57b8403ae5809f4b19ece227c6ef8299a89ee95b1cb2647241b4aef12bc4b7c101b7c22aab957a3eb67cf1c3d7755ca97fd73918c04d6cced5f011fbe1eb56d918bdf53ac696f23037cf98}
\pessHexLine{e64742f933e9399ea11ba197f8f4c3d7ea7dc8d3425ef1b94e3c82f1ea33e257117a0f88007d7cf19304a5ca23dca7f2f311ac0e584f4fb6cae497c88af6057716c575ebcd8a984116c41e6a7398b3de1906bd3b88c17bf9b603739e24d240da198a680bf4552c340915a9742d68d3b0663c64008ab891b8acd9b9e8cf95ae4ddee6f231fa822e12481bd577d3137c72dacae0fc009b08089e51902ca9ee932f}
\pessHexLine{93da313d869d4ba1dd7c55b365533b2618acc5eaeab01e1714cb0222a0a3a99d8dac51776652076d4957aa6df10bb375ecdf86d232c2754f144f09f7c57f9678d1347a6faabc7967d62d59f1d146a68e834db8aeffbb86ff01504b0304140000000800000021007545b18bf80c00006e32000021000000757073747265616d2f504553532f436f756e74696e674469676974732e6c65616ecd5b4b8f1bc711be}
\pessHexLine{f3579411c0e6582465fbb89612bfe44b2cc7881404f082e136679acbc90e67c6d3c35dee4abad881e0dc8220418ebe044802e49ebbf34ff697a4aafa31ddf3e02e57b21dcbda2567baabababbeaafeaa66b429926d2647e57699a531a49bb2a86af8e2d19327b38f8b6d5ea7f9e987dbbad888bac85b831e8b7a9da5cbd927a216b32f1f17c9ec23a1d27860d467c5691acf1e7db54dcf679fa6f9deb14f455c}
\pessHexLine{e3cdd107c77257164acec18c53126fa022a3fbd337463f838f8b3cae642d21494fd37aba448513a8a44a93ad04e1d41e7d94d60a4425f19e486053a81a547a9aa7ab3416790dabb452f50c9eae25681117459580cce322910a4e92e9bb27b311ddfda82832297250b5c04595b85470b196f55a56803fa0ace42add418a6b65b4d225a88dc8325969d9a87c9127233d1907d114abacaad32cc36f689e4a263378}
\pessHexLine{448ba3ed21cdeb024ed060307eefed323aa189681434465a8f04ea2a7732ded66299c909a882842a097525729592a9144ac015d191b42a2d29aa4a5c4e97223e9309c4e4634039a36d8e73cef0c2a64c51659c06271d04a01da6f747a35c6ca42a452c43a07c425e50e49c293c46234f3d234f97e82036342cd35c5497702eb2ad9c01ca4be44a7f8323f82cc5116467b87ef967b8fec35f4700cfe1780e0f7f}
\pessHexLine{0eeff0e7251c1dc152d18571bac2afb8a91cde83dfe1c55926f3d37a0d324323bc13c13d2377895ae1b0a2921b7d6591d5304621de82117eb1a3e1414be0d143585ee2f2699e6c198234e822add7ac529e66a48e4218c331cb98f3f598ecbfa4a1e91a07e03580582849171fbc1f4c9840595c2cd4368ee77cabd8c853a14df99b32b1bed30833402757892a55453e8393badaca13d8203a7bd0676cac27c827}
\pessHexLine{b52c71f32cc30c419fd4b87d6b865f95bc4576c3d143daf6ca8d7cfe1cdea0d1f85b8b60f32bd417c6de98310f7af34d3d288ab44bf22297235f975f6ff38ed3dd87f0b2a794c1c4c42a353100612dcc35376681ff136416348215a03bfa12dfd573dd1dbd2bc2187d50de226ca423faa5ac3701c6be553b468d6688f60456b8cd5cee6a5ac8dbb95e41df5972e858903683160681cfcc605edd33d90b7866d7}
\pessHexLine{c364b2cdac1f5fb07e63846ecf8a9e86b8156d373d9bdc4f572df01f9a297b02418b3c95b9ac44965e51d66a69c4cbb4a3c50402ddb2b1b0c05970dca87b631479723b71e8890151831dc3d276b0f35cc8e38b3cbb1c9864975babc698dadd6ea3bb460d5604c1d468b25681b0e7dade060fe662a0c51a51a7e1cef059d0f840841e2d60abf88c58e38d3ee850523091de054e84e040a7eef737c241dbbb0321}
\pessHexLine{96ede3872fdc0e1e3f051ec87ab8a75ba1806c640cb0a09113f85cd43391248b2a3d5dd70b3cd062992dd2d56a1ec8b57aec7807ed4c2ffcad4c7c20cd1b47a2462c8e33ffa31d1221c8b71b5921f9a1e44ea38a159f054dfa6fa80eea0fc821443635ee2426a3f800e88187153c881093426e811297fadd2132009b30f318ab85c74b22e33441dc9ac398065efff1eff66c6631119f3a4d30b44f9f1e110f42}
\pessHexLine{01de81740868ed1a2df0b631d8b8df4e08216d8efc1f09d96b712e79c85be89e9defc430ad0749c503b59ebfa4418e3c21a3f26fee829b3b7bb3bac064460beb38d90551d21cd4f4dff7ff190a1ee766e864f6208a265efcbc35016363b37cc3a9dc72a45c3b592ef00fcd98078976343ac748238e0dcf4ab421d2d21770fcb9fc52560594f3d1482c97953c87274cedc76648443661faf2dfbf01d54750dab0}
\pessHexLine{d6fc1d0b8f3cade5545704d250fef7f16448b9a68833a1b0481219c4eb228d09ad150ea3a8150c53ac05b68aca0543f0581097589e128d9e78456b5862407d03baa880b7a18c34cb1bebeaacac8a042babd38af47b7a51e8abea72b38131977978592f52467c7956eb31d18ceb0e9af605caf8d40cd39bfed0902322517571aaab2642342733aa146472ff4c5e6214624db79158965412f9aec24f928a362c53}
\pessHexLine{b1122a4f78b7c6e05f645484ec35b8b68b2c8d6f040ed5b34aca5a8d49f05b2f091ebbfbda46fef92f66ef82c2bf4cf436a2649e6723de84dfd8d147357b0fa694ebd804c49a055e31a58a56b4dae67a399385c74e5562c0ce7943dcd8e9da10e4901adf99140bba23140beca7c18d8d05a801eaebb62702d24b3b27cff76e3adca8f1aadb4653165addfd52d1691daaacebc61e2760bd487a08e529a6b85a0a}
\pessHexLine{6073049dc278a68b2a3f9a180bbc0cade89b673cf602d5c410e099e66014ded77ad4b2da60e19c69d07ab11b19cc12f8edb937b002eef42163add8a05a5e6248738ed1a72d5ae17553f01a1d7f127f73b22266925d4e285ab32d772a2af97b1953a8a679b9ad43d2611dbfe079684ed571b68ebf36430d0254730a1f442ae411638f6fe01a6c4bca44b395c2c2c644aa1a0cd5be70f5f010f51005d14b126ec3}
\pessHexLine{6de1d86ec4e701135ad02303825638a8ece9933af7b9c152374fbaacb799e9c03a616790bd0c0feed1d4ab8fe2567de4f2e3707514d6443d0ef1143425116943a37b6a24378bcef674dd7c370a566135dc83114b4f552ff350dbe502ffcecd39ce1dc2c41ce3faf455a621a7fb354a6c28a24c97d2d1f42036441ccbb2560b7bfebf5a7474339391ef2510b36bf27214e61a93859a884211f1ba2fe47a1dba12}
\pessHexLine{9847438f9a0e00deb4b9495f31a9e83587d4e0ee276efb13b79b570ab33d2bf9f26f8eba5680ed91ab98e3366c6c21ca32bbd43f270df283d51df21129ad13da331b450a23da35d463a3c67ddd16263f683da8f2d525a672852977df896fa7495a5ff2b1518b0a299e3d3d7af1ceb3a8863e00f014bf9a02bc26bc8f19b2e8b3c8025ff731ae5ffec5d82f2c7b85fb7cfded3fa0b742ed26151aea9d2328a672}
\pessHexLine{b8a744d5ce0093d67949ae5c5e2e8c27fbaa71a7d6a8afb2b17ea2e266dc53e6451a2b1e28c9dc3336cda2a85c9e2594a616598d42e74de3fc064b8c4ce565da62e7ba3a4364635a955f2dae908d58d86aa28017711f9bf6bcb9dea62e3df39b723aefc35a3e28f8c3f8b8ad90ded457adb2a1c467380f3bae6dfe6e9f771d453399a59bc625c7eb7c628a52c7d2502286209e3c3b994cabe282b22b9e45d457}
\pessHexLine{2116a64c94e1e144e1ab75d605185ed2f1caad217acc433be80b541da03a012cb45c2e325e215ac73f4c34455ebc5e7ffbcd1b70a50bc2262b5ec1839e54a19f7e1d9c28500327b82bd43c483b58ea956da46a4b7af9e1fae59fba59936240236b4805cf6777ca85ee4850983ff0ccd060330e33cf3a053f87a2e5d1570c3281277885d32b7ac6e7d62dabe2b4129bde83c0881aebef6171e31e0845fdb86b50}
\pessHexLine{b58f1a11e7a8dde4fdc59b95590b3cee6fd12e17ed56f9f0896436e8fb00eedda3d8ab7b7898de15de274da21f8291dda8299b2d54cc3e25d2e6b923791bb9c6a1adc9a96c47697ee3dd1c0884f5196641d78fc4c34299ce4193225f07a7ebe9a386ac2de8a32e7bf3d8de3eea30ebe3aff491d89ccc939b79a04b40037c708807aa1b88206d78619aa6cd71631fdcd7f4f0419e4b0cedb8c0f30363bb664449}
\pessHexLine{34abd739a80bcd11910ebae6248f7af28add946e2fc524adc18e07e6b2e1a60a67535a4ced693edd9430bc37148ee77edf897981dbb5b9e8427fd449843cf6f6e9d033a24e5977aa1bf5d48312644f72dcf3a4686c361e1d9c273def38212e61367dc7bba4cd469e059062a8fcc489b49ba48652544f827ab5f4e425a7c6ee07662607769b9e6e979c065253e819af1fa373558b3e184b132ba40cc61667dbda}
\pessHexLine{5c46f1be2c76064fbcc7265e5a5113dd36167472d2c266ab4cd48f31ba1bfbb9557f8984f5c63583501d37c115391e6d9e41b053aed2f2b744b8880b1bc9babb8974ed86c7c7f40cd27f654e3f803269dceffa6ef9d523d54bdb7057ba7abff3b682a4c17bfab440e6905d7ffd353a1f137ea213feb28172e29288bfe53b77c21c1eb4b4816e183bb6462d3bcd813d4a9b6ac62f6592b09209f6e01515062efe}
\pessHexLine{cd87dc8deed22db65df8e6cdc05b6976a713237e6f1c37bd325380eb63ed034e39b4bf84a38c575f7390b57956d22559ed87c964a603689f237e23ff05186f5f7ed6b27b3ca31ffa85bce6150be5333ca1cf694b92d6223f95b7804ef3bc60e8906aa0a57ac93d8f71d08a3c6cc1c27b7adecb0d1c8059fb253a7d1c2cd7c8d50d964e7350f79526707893e8d036d140a3c80f8b8620749b454ddbc7bc19753e}
\pessHexLine{318d647e5e3f015c883f0db7fedbac7b65c3d5706f12491216824e378b1c3fc5f2409fa96386e5afdef305fc8642e2baa8dc356ac4a5795d1570fddd3fd74b5ce9ecfabb7f79cf14c899c82eccdd5f2cc2bb068b94de1b60216c5c7ee018e4ccd09dd51d639e65f9a2884d9cf9fad0db1a6773ff0a7aff27d84f47b30376e5cdca501b515102a3578e75c23c6b60a533d139b1a5efffdd834b7a7ad550f6a601}
\pessHexLine{85096b7d1ec20b7169cba50ffdce1cbf970d4d0f1db187314b51975197dd34e4a6ba21670f5d54363870e9a0ed76e1fe1f4edd9e06df8f7722beb6aedf0d24e0153a7f0748be72958a7ba12da01e43fd40cbc27cdbe84eb3137ec74e615bf951b7dc6a770cadb6a311560abdff36e07f504b03041400000008000000210013287b1636120000ad46000023000000757073747265616d2f504553532f436f756e}
\pessHexLine{74696e67456e636f64696e672e6c65616ecd1cdb8edbd6f15d5f7182a2b0e86895d88feb6c1a3b7180a2716ad4410a64a1d0a478b464962269925a5d9200455a04ce5b51a4e863fa50a0ed17e43dfd93fd92cee5dc78d34a6b07085ac71279cecc9cb9cf9c919779b44ae5a85885693217c9b2c8cb5a3c7dfcecd9f4fd7c95d54976f1417291d4556bc593a08ed3249c7e10d4c1f4e3a09e3e4b7672347aef5c}
\pessHexLine{6e8abc9233a19657725e2779361abd75f2c6e857e2e3d55296c93c484508d023198988a08b208b441d4b31cfb379296b29c22413919ce7912c47a34fe2a4124ba214576400b4a2e561529f547500ebeb208497405d2a973283478055d4b9c80c46c234ba82bd79594dc5437e70a71249364f57557225c532d824cbd552240c5ded155741ba92225f08a4940817ebbc8ca6a3e732430a1fc1f3e77484e7455056}
\pessHexLine{fa7b2985dcc8f98a487b80109312905d495852d1eba2ccaf24c039796b34ca82a5ac8a602e9bdc7f8c18e0efd1282f64d62b19e0ed89f830d9c8e82495d9451d8b7990e519b339c982722ba48232012e56b5a8928b2c59c082ac46168a455256f5540019915c087b28712aaefff27771fdeddfccdf1f25b0ff519ea72321be126f4f842fcede15e733fa7a29de14f72622c34720bc2492627c5f7c0ecfafbffb}
\pessHexLine{97c83c717aea42bf14e34cfc5ad00a6f340206e5a55c3a2b7c759ef125c0245a008418374064de54ad3a836fa76722dc022d4916ad48f3e0d985cc6419a4c90e180070d6491d13b53b59e64869b9e0c354abf91c9627313eac4095c4b9c53481e7b35e1a593b5c12c7317eccc43bea68f0452d6a510e2467b721193e0ba630cfd2ad382ff2b58faf6622a8459cd1eb3800858e7744c899789bd1887c292f02bb}
\pessHexLine{fd3cde4d847b48a273d6618703b100886feba329a860f2499d5c25f5b64d5907f6a447bc33da55aec53920f3c518fd0958bb9fd6f02d2ebc99833ebbe3b256dc85bf9906441a302b90f299009306e6296e845b7f1ea0d9c5b0dd51497af9d38f9a1b8c8969d154c8170030f4e1a38827c2799a2f90c2b1e6aaa7375b1e2bc0014256f474f75771be764e64c0596523c6f949f6053ad32be957e02a8c696c2ab1}
\pessHexLine{4543358689fa072fe1d1a6b2a6b1d59f3da26c1c0350a39700e34c7ddc561eeda42d3dba096f1aca098b8c7666498aa643823ac53767e0181006d2a6d0e3c15155fd64b19802cf91d469b55d2e1f80b30ce635b8c9a4a2070412bc7d253688d5ea210bd22276509318d10600aa7a4310b644cdbb4a40ac49b0e4ce10931a3aa5144983d4fb37b888450362dc548d97dbc6cb6de5e81521664bdda8c77ca28d78}
\pessHexLine{e7c1bbfa74f4d93124653c28e0e922482b898cac4b7c96d4d2a74713054ed0237e49bc0ea268221cbc004c2d050d65b6039b2eca87e585181328f4d43ffd08aa046c07d631b3709f67375a3deffbda068be4f4422573070a41a317355869369729a3f286fdadafe228981fc72947fd4f8908c7d5e2122dd831ab393e42f7cbbb9596074501acde636d23e7645d37e60b7f6001e3f4d1b7199d200a46a3aba04c}
\pessHexLine{2875f9b2e0f0f135781ef919faf902e20dc66358f991225e654beab863feefd314b386c2f33c15afe13c6ae5741914aef579d36ab5e484e129662a22108b143402d319d40ccc7a16984980c517ab9a53244e79804e59991cc1e43943b4349305fb6d6c0545067e3e6ba61011ea4804d1824882e79469d5c1a5149131ce53077f548931ad89cabc306b80b3f91248b7bc8413196d32bbfd795e9620e79b394b38}
\pessHexLine{1a7aa6fc28bb5aa2c0f8112b3106ab759224f1610ece33bdfee61b30b51524b922c4638676b739834e8ec7ce69f909a20316bffcb7b2b7811553146e2d310160f23bee5cad6eb8745ada72ea4e045eabe31eeadd9d6cc35009de683db30e3e4229b6130dd0d40e63cdc7375d1e93051b54dabbc366b31c63bd0ba99d0cf19e3a483026f6a953af6cade768653d2e47104e3733c843409689eb1ffe1307c08cc5}
\pessHexLine{f50fff456094ff101d1ce98039e037b1621935dc6a5391a6c4c4b10a584df468392a6b4932140f7a5964cfcc835337b314954c5a211120a5433e2241527526432f11bc0f7e536691dfe018b1fb4023d45a7ab311869dd7648a4d5bbca595858ea176cc894288b5a646d8b0d64404b4d3215d5ebca7543d44c50931138d4347e975fe6ab97ffded5f85c91b6d200d75144de2bdfc0573bec864a4b96b12c65f0c}
\pessHexLine{935d9e0efbced7c0e6bac366c74c9beaed9a0eabf5c452a45e434c7557839fd2b6a1edbc2d3264ce8e8a62ebbf762c402dad30df3cab65511d2c26e6e158efd391e60046b2b3c36076fdf24fc20435037ca2902bb85e8ffbb57e2fc96ad0bcc849cc239bba9e5b38c81a7ea6296e321bc5f0242880892ec7679cabbc6ffa19147816792924a47fdb767767a2385fc701a69eb036c9825adea95452c3b85a8d8e}
\pessHexLine{8f57cb1052c9030c63635eaa4e44db44802f2315e57749f1c704e5c886b141e93b29a9e1e4c698c64675723e811c0c7cfcca699239c7cc97103726a4fdedc655a01060f246991ce570e6b49f8243886e73caa7e8d7edc93a464f67db508c556d8e88f24ed8174d1755edf51e115b7790f563df40512a2ee516e40a20406611d8a8d3c76a09da34b46c46aa56fc0e60dce28c9f3d81f25e9d121414a1e8e4aba9}
\pessHexLine{25e624fb33ccc626ccff6fc17ae56fa1ce54b2b3b85f319f1c3a92c9280757906059ca675895eb0d7b285105d721fa314c584f10d8744280dbb35330668d98b0c198b0a198b0e9e49b50939d620d4e7d981e4f279aed80695d0659451d1c53d3750ec68d2df68b808fac56e77c57f02784bcafbf65a6e89f34bc09c51937f6e850a43a687291641211f4e687bd152b668113f11b1fff686220219cc74176217b}
\pessHexLine{da96aee33a3ded48ac474970d9c66d80f416c6c07ee4c9ecf03c37188684b96d78847d221bb56afe52b2a35e5320ec96bddeeb4b45db39d21e656ce53f1dddb4ed5cca602783cd1b5ed86e141d9adf92537d9da20bf70bee083fe6cab1e1ba3bf2eb115cd8115baf2d64496a0b683465beb718b69b98184ae9548efce76e8fca34f8fa4c5db8dde1138830985ff6dca131ed36f2ae32f0849787a751a589b7f0}
\pessHexLine{6567ef757e5f1003c64e5cc6703cd6d75d0f5735643f759e4d19a3a86509452d90d5c982c5986e051fbf58255710d6b9a7391125a0df917b22d1a070759b69a8836264d5ab8bc8cd871930712e0bcc59081a721b3856b12cc08ab8ab9625784d894123a173a689ba7333051b4131cef9cb17ba2138e637f0f543c8ec5e5033cd6941557472cdef2eb79033e20572bed220f6f4b3e0591784224d91281863a5db}
\pessHexLine{40d8daf53abd1a5ad40ea356cf1946a3f154f5b69e545941af7465e183628bf3413a9dd6126879f7eec045d3c91f86a152efdcbd5608d1799a6b05c76d1e02431313a36081a722b424115139c47243555c37b67e25aa7c09f1d9626fe06fad6ea62ec08d2bf2faec0d1e93c700d499ac2ac8214cd309a584a556906de932105e2f5629806737e19625f5aa486543991b4ec1d7d08f720eac90c641b4937652d5}
\pessHexLine{a6ef51d04b2cb699413657be7ef96792bbbe2479cd5e452324d5b28dd956e28e6fdc4ac5be3803aa9d7eee60fe3dd0d15d658b3c8d5aec501a607b8d747e11afe1cfa6522d47f6ba14d4f1a613ce609ab7a65710d0954297634bb9f41166855b7ced248619a8fdd5001395c765e73ce8f681469cc0b8a598886bf1da1b39d78037f6ef9d2a40a735ad7e8d9bcab4fcb8affe47dd56b7ef8bfd396ca88244952c}
\pessHexLine{baf7124e2cd21d6e263b24916854400d8ae0a60b03c6e972c470db24d5ca812055e60e3d4076d9eac2aa11d70db67680c4dde47d9bca654a3b5b5374015bc2e9bd819d4aa9adbd8c9a2544377db750e9a42e0180e77e07cf44dc0612f2466752387044e34a5ff0a4930865bd96a0535cf3a3c2f27453d61e7d3ae1646a91006621796ca96af850b5c5577a6f711c9963b5bb1d2cf1635c135ee77daf7c1338d2}
\pessHexLine{3784f2caf6c679078573d762e7f8e476a66a9da138c0cb1b0b6d5e99a0b4b9438916472201c5bd945b5deaf6d82367b7589ca39cb49bec6be8581631e816c4dd84e0eed054c06200d044f80c4ebb79b4db8e746f6c8628332ed17a090553da3c991a97a14bb423f8d74a241a3bd541266eccc0fdeed44cf756a7654986c3ed9e85c32ea09ab8655b122cc4ad88b72d265b5fe4d3ff63d3335482eb4f440c0fb6}
\pessHexLine{24be2df906a7683550388f5a3be63f1897ccc8c04d11705f0cdc8254809c7b90deacb9c5c44ca79118afadd2c8ac1d6b558b2f8a1b8eca1be5bb89253b62c94eb1840fdd633e436e0af3560a46b7ae044737d83c65c6d621bd5eb703d5fdce58c3b02534d3267d66d4e91bb4c459ad53038e250fa1a461bf02455202d936d846bd2aa1bacc7495de4ab8759fbf942fc09eb0fea460b22f86d4798d0cb99d6454}
\pessHexLine{85885f5fb7bb77b3740ccb07782c8c5747a5d7cdfbaf6c9f5fbcfeee9fac65ed8bae583ace350c28011f0f198005489e5aedd54300aafa93fbe8b0a5b02a0659b970c03496de54a6098fc9699ea86ab0eb06d06c8f7400b269fe289572916a60e401506d9fd5010e0781a690fa2438bf4da90cd58e48f65a261771ddbcc64254a681c4f774e596e69921a97574efb47786486baa9a2072c687a87948453968df}
\pessHexLine{44043420fa393c31ad5678dfc417c0dbbd8dc6c6729f636d93cab17ad8338636ee20a3a55ea37388258782d0e993a81743ad5cdb87b073cb81386f60bdfd0c41f3e8fa6afa558f6eeb2c7ad0ee11b171e15743b07353dc02abe561a08f5af734479c0fef1f7b0fd799316c34fbddf1c2d699342b08f2003b18fa993b99e890705704c34ad1e89ed1c6de595cea6c2b2c078d6c3dd04d2730a106d51341898433}
\pessHexLine{25ded23fa7c9e6d273c088eec6f15f7b4674c3c34674dd895a3ecbe039d4642c0ef893dfa331599dd1d22f2fa84b46c9380803dbb6f85b10f66a55fb26defab855514061a7d4a1edea1ee51b31e65b6f1d84d515f4fffe41b1d61b1caca4ea81aff6d18760133b40c6b6d40b5348e7de2e98de9f56c94ee2078fe74ab55fa62bf3fdb4ecbf301f77271e029e0a186f9aaa3cbde7a9bb7eec65d12cea01d609cc}
\pessHexLine{d257e84792e9dcc08c5dd613188f32866fbfefbdf409dcb106e499a1bbc71cf955c31a37d5401f1b5e58a5fc94536a8734c7aa021174ad6a33685303c0f61a98fb2380416d01ab83bf6cd52a06469b71c830ad7ddce757325db0aab9fde71e1227bde1952b171db720c1f0291488df828f82c84703e4378d60b8da7379b48a3bc317c7a987d63a771ea55ff5ce1a16b847bd06471d2c8e164f7984a5d5dd9ab8}
\pessHexLine{f8dcc1083c4cb0673082a2dcf808ffe28478f3dc6d306099dd975af4fc38683634a1e10276873186b5d029e60619d7bae03e6c16439d4a33bd3515d8627adfe9513db916b443bc1d4e709c9a7916087e9f88c12188dedbf5ae47166f9a4c90035d7452e727328b30b49002829350fd68aa1320f8357eaa493fcc0c4a3157f5e05b5c5ed08dde2a2cf3153c6c5e0e6996f8bdfdaffd86ca8679407ff348af8ea5}
\pessHexLine{63af3dfe1cedcf1e8fe01958e2565dd13e27d3dfe2d34daea1f6f2eca636aaaeff1af5e1b81bad6da45f1625d58de3b653365c8eaf3cddeebab4770903486d8570035600db6a62eda5c1a32e5b830eb28927208d32c1d04e3d161c25e581096cec2f651d44411d50bd5bca42d2f4e28b95c41fcc608b066be052564944d97d4696c0cc5d95126a405904a58c1ec1ca71a17b60eb58965880ef6fd4a030f3f5be}
\pessHexLine{bbff3fe46bfc09ee5db51af4aad47304ea31d54be84611311ff7d12a49f9e7d8d56a01c7652460eef2814891157c034cbf4dc5395c484dd2b4524e615924a9ea41d10f85f87874baa3ba4ea70dcea84c3395e0cb50ee7db64698f7f75e71bfe2010e28f41a192cfbd2b9f7e34f13c568a849a7f7270d182554133a10cda7f7cee9d14c7ccd4936df95eba3e00050d63edaab4dc17c58e6cbbe43a3a6e9b61b7e}
\pessHexLine{26faf103d37ef3188c05d01d8531bfe150e7f0f998504bbe62d7b7cd2e477d747b8a2fdb075b662005ec8d7449a48ce068025530e9a383d38fb39fa30b4d221fd471733bec748f9f60c3cf865bc80aa22207f779eafca66fe9ba317660ecf42bfa970df8ae92ea59ded3ee251b56826afc226f23290cef91951b3d0fd6b476f8747f77dfd2ad498f41d82b81c1eb5ca3bdee7c7c05a117e8521e98a5150776a8}
\pessHexLine{ecb94cd3e7ca332fc4f3fb778be7220b20a450b6069a23cbaa5f7ab8c767e5bc952df43318a19a86047ca12665be26c653a9df3757715747a12677cf2d86c91e33409493ee2406a7b1f4fb107de613e69fe20b949592a663e81fc330bf94a07f0a43152e45baaa28705373af978d04ace282f536834dc8a3be593b37644305cacbf0bfd72f5f8a61deebe19a6674f778ef7935a394977ae143c32d7b465b86ee}
\pessHexLine{b420eeb33ae95faaecf176b0ce49cc7174882aa87ce1c3672c59608127c002b0f4e8ff3750fe0f504b03041400000008000000210012a309de3f050000b012000029000000757073747265616d2f504553532f436f756e74696e674f7264696e6172794272696467652e6c65616ea558c16edb4610bdf32be648a53283e468c045edc8068c164d00078800412056e492dc862269ee4aa69ce69216057a2dd03f}
\pessHexLine{c83ff4de4ff19774667729ad444a96520781a9e5ccdb9937b36f569e97f122e79e572d66b98840ccabb256f0eefaee2e78532e0a258af4cd2ac257fd16356fadded7ac90f4ea10d4955077552e94e7fd30e14d554a3e056b2e79a44459785e59f1026484bf62b812e9db8ad74c95b5f4bc82cdb9ac58c4b741dfd6b12858bdbaaa459c720bb0653112a950727bedba884af44b77022c9b1e7fc3c0f6da072ed2}
\pessHexLine{4cf1d8f35e9e9dc125605618680e52a405463ed3219d5539855bd5655ab33924650d2ae350da88e1c182c0ac6c02387be9c53c595bfba2a8160acee1967e0ff06197cbcb38164a2c79f0ceba9c5f7800da2d98b30afc645100838befd73bde164a93012c78053e270ef81571c382d781148f9c1e0603cfc330b1b8f336987086bbc6b21b13ee07fbe3b2de57d6b9cd4c18e70bf360df5ae40b98ad1074512465}
\pessHexLine{1e1f8bbc056cd61043620b4259e42b98fc24a4a624c4ff537cc5aa0a97d7ab5159a47598f34469fe545d226de136c4cda2d01d1a44e5bc0a35c0b0c3abe589b6e00d8b146c280e972c5f7008f19fff335341ae42223c943c4f2044caa9f6fc7e21d00ebd784ffd6f4d7a8de5eae9cfdff613b4b6dd655df788d3ef814e7e6dd656da580772359f6fbac1092f5425d1d789d26f3a81b66dd27ab8491aef869ac1}
\pessHexLine{be6ea8073af1b5db217d4e73d2e90a3ff215f80c777dfafd2beeafe32714fcfc377ecee8b141b2be827ef57cd312ea8f04da3d355b6746c399536390071a18b68c4e0709909954658614bf69137b818eede9a81f60d2693de336745bce2ee9b03af6c45b68fa71b6723bbd03301d1888fe66ce9a4091f887b9eae96c9bd47453b51ceb688ad6691d891f7499a9747a4b3f5bdab5e0a6447dcd9fbe7c31ba36c3}
\pessHexLine{a2a2b2d9ca0e2c9a2b260368e4b3d5a66874b1778e09c642faa478caeb56ebc9ce36ac5cd74214f1420b837d95f282068178a4e182760f426568f62b1422c7806d8b646cc90147c1b9d968323578ba0cccd6c14968b8d12a84b19f9296105ad3ea158a2499c242d2d6d9d26ea52b3bc9f8b095c9e1b36c0c7b329fea24f030e2b0008614679b6c2226b97492a59f3661bbffffdedb60eafd1b4d5abbf986ce8c}
\pessHexLine{b3787dd8719011a7fe0e5504106040d97210bcea202886313fe3f5daf1724ecd3a4177aac823f275e0c0383f8aea0312a9012c8a5e978bb9fdb89f22fa2179d868238d7a22a33104b98666466981bdac53f0b7d406ddbe837fffa1939511e19a1ce76a80d8a151845386c05e3a3ef61cc23da3c266d07b1fd338d6744b2f0f6d3cec996c9b19be162c03ebb7836ad03e921a0a9c390e3911abe390dfefb930dd}
\pessHexLine{60fd56150fc80afc9367380d866d880ed7c491efda8476cc77181d74867c137129f7076fc26575bda2fb7fa04ac5f26bed7320959eeaee16f208c46e916daa8e4ba83334a3a99b2c609dd6373951fc42df3a963cc455dfe96763eb794b560b36cb397c1a230bef91cb179fe15382cf6378fae32f3a2a9fcdc52de632aa4545b0ed65dc1f6daeec35c7559a13edd78e60b47140b0c4e6b1befbefff7e15385be9}
\pessHexLine{bac068d089e15a73706a04ba1ce363ef953d298fdace3b2e7c13e56860ee0f66de6fdd804f63c1397ece5b73d5388d09ad5fe3e324ab9f06bf9ba6b9d0258e2c45192b527ea4249e4c4687cef0c4ba60c01471680574733e86701c0e513fed2f8a91add3aa32b17a06e3e9b7ea686fb13a723a3ea09f3dedbb2ba06e9edccad84999eadcdc6c27231e899894e8fa7e93fdb70bf13e1a9ed7e3e4a0def6907340}
\pessHexLine{70770f29e9182fe2837fddf90f504b03041400000008000000210020b311bae00500005b14000025000000757073747265616d2f504553532f436f756e74696e6752616e6b6572436f73742e6c65616ecd58cd6e1c4510becf5314e2324bd613d9cac9c112ce9f8894441689408ab58c7a677a76db9ee9ee74f7385e236e5c7800e0980b07780238c39bf849a8fe9b9d9dddf50f2440ac7867a7ababebe7abaf}
\pessHexLine{aadd88b2ad6922db69cd0a608d14cac0d1e3972fb387a2e586f1d903660ecb92197676a5d843a1cda6f523c51afa39d1f36d0251c117548b561534493e3ba6e752683a8120ae696198e0497277e7a3e463703b680953c641117e4a9586b7cccca120d2b40a57a43d14082f41b755c5cec190694d7592bc9a53501485384a95b4102555719b0683ab4e1215605c0a7bc6c2bd2dd078fc5608ae8d6a0b23549638}
\pessHexLine{cfd0b6da5b877a49a941700a941bb50051a105406afb7e0133caa92256c919b5fbef5bbd8a02d3c045a2193dc353485d03e39a95d49daaa8a4247a8a26a1416827081585085a64b570036f5aaa1659b27337493869a896a4a08300bb50b934244252bebafa88cd98d1abef1e730c107e0e0021ce37ecefc1c42f3ca25cd3c37a2614a6a67187979b569eb02926b0a77175f9393bb7c91980e919b35e045c0042}
\pessHexLine{87952d22e78c28e6f2f78d847db8fcee876fe1f8057d4d9500394992925618462a89c5485a7a8ff7c12a83d4ff3eaa6ddce468348254e1daebe702e134c2a7e0415a597b216c5623f8f3277b10ec1f2400353550e0e37a6964e1dcafd027fbbd531077516558c5f0807d78d83d4721abf2f2dd2f45b63bdeae3a17ad91ed52f3e5bb5f5179da69ce5cad946328b2bd519220c084a24d1790b8fd9671c123f090}
\pessHexLine{2eaa5d5cb25d38e87487d8f5dd992e70a74622c08aa917701c45af77703c50db7defe236d9e0dd5ba14edf9b6f7b70f9fdcfb07b0f3ec1d234cf289f21fb84e54f40c21db8173ed796efc0aec7ca76379da91d3e1c6a9547b83546cc1469d0ca23ffb415a7618b2b2f34256edc86d8655de02f477ddd9e9143699a22fcb286c8c76f5a7606e9549cfba7a5dc282b88368f444390af52149518f86acd80210283}
\pessHexLine{a51d00aff5d1e725c664a9d8612ebc0e61e89dbb097541783cac82f1aa1a04946898e991093270cf7e17b07c99eb4d2e78ab7b321be27cb0b9256641e0814544a7baefcd71a7771ccd195faf6beccac0e634c7ff6378d27247a859211a9923ee26eb49f275f4f753d42b9d9bfbea6ac9a984aeb26ebedb97dc325a6498fcb5044ea0d5b6ef0dd86363652414c78cae03ddddd981433b27143866c4e9204e2463}
\pessHexLine{372340a544e3a78a38aff891c00e1bd66e3b06509501f6725bfb51879f373686fec4773b7cbab0fd632e1812da097e0d6d70e4d331c7dac517d231332a3b34700217d96ecc57a40e1c3762119fd2c5d2d92738765093b5dcd6bf8cbd38eab8c0a25ee19639c159602e3dbba0b0055bae252d70870cd65cfef87bb4256f10665e9727a6a7686b2cb8d001e7123988d3fc025ffafec62a981b14c4d3b33352c3a7}
\pessHexLine{288bb1e5cea18edd86404ca37807591f214b717d0e7398b1ffd4db0e2f8e5173fa267753d952a57303433873a17796e2146b1ff6ac7568e62428d3ed14fb8e8caaabda53a205aab583d69a7a73529f918c36d22c207dca919a70fcda42b89db13ef0d4059e94a54336cfbd925b19bcd15e7a4e0a83ea33bd681ab47cb747e52b58bd92d0df1364d3d5ea8827a10ceeb19be320e25d3db5ada827d3d142e7a185}
\pessHexLine{4c07bb7478e6813b148198ae217a289baec37a34046fd96b452b8e8cfb165bd868593393b32adc745c6afef8ad0fcb10ed4958a8ea6d59d9cee0ff5e4e5c170878ba7d2fe8e176b52dac2cdcaa43ec7550f8a7ac7513d2da9af72b52ededea91994fe4358ce677b969e105c156dfd6794d73ff516169de2ef88e25f69ce2a50bee2baf1927f6c2e68d150d9d11df0ded95dbdfc7fdd51a2fbc782dc61b3edeec}
\pessHexLine{71a4ea7a20e36eee723ebb2e2894c2c070aaddf1789bc6fbb346321cf6c5ebb0ec0eb733ff97becbdafe94eec1d788ec0ed051243c84d4bf72069facd5c307e99657148d33ea18b74d2cc9bba20f264fee073a5eda9bbb192320728d026ec8c91f2a66696f208a0e86fd51e1c5758c3d8c5574298f3f1bbcbe09e7fdb73eff2f19712dd42e8ebd40dbd977db1f99fe02504b0304140000000800000021004db7}
\pessHexLine{6e013b060000b811000023000000757073747265616d2f504553532f436f756e74696e675265736f757263652e6c65616e9d58db6edc36107de7574cd117299137711e8dba689c3840813435ec3ec5d80a5c89bb22aa9b45ca5e372dd0872270dfda02ed17f423fa3dfe929e2125adf616374160af49ce0ccfdc0e675354699b2b51b7b35c27a48bba6a2c9d9d5e5c4c5e546d6975b9785119fba1f3136d9fa7}
\pessHexLine{a9b6fa5a09f1d5a55ad6955153ea348c4aacae4a219e1c7c263e27a7a41abad1a9cd0cc932a55c6343e634ab96077555b7b964052cdb3235427c9729a348368a1a65aab64914cd6562a10b094b36c361625b18a81b55432e252b67b98aa8ac2c848c6d702e72d92cd481c6e50b5c5f612f576642a7d7aa244959bb5054b6856a0039d50b6d29a94adbe8596b95a1aacc6f495b23549954296e98412057e5c266}
\pessHexLine{642bba6a5573eb7c49c6ee4dc4c113214a5928534bc05e8bda79e78c10550d0826c1474a277af16d8d68d8aa31fe604de9796bab02871bdb2f19b059df3b65a4f8dcc855b514e25a369a2344ef6a3aa2fb5ffffa992edfa8b7aaa9a89e0a8188568d2a7a5f62a37f8468492acf7bf120c35f25ddfff60f3da3eff924e48d8913e55d967d4c8774744cb35b4124eb1a117c23ad1389733529ea06fb99bc569431}
\pessHexLine{8ca7f4456fcb6b11ca888b4a5b36d0dcd0655dddc4a64d9229d655a1167285b54fbd031bcf381a41eaa37244afb5b114f8df673967a20ec3908206676fbfa9522ce908368982cece892ea9536f420779e51a8cbff699ef24b6fd1c47aec7be06505d4574fffe772ef90bab6a13fb5a62c7d412d5ea2d603786cf14f33f215235a7a6ba39e13bdf5d0da9c016fe3ec7efabd06f329afbbb3f4863f90a9ee03208}
\pessHexLine{5deaa973c21bea203a63c10c424774d64164e7eb952960c2f928088f9dc20426cda490758f09716a8b1d19c1f12724c4a763e55bf08c1eb1144a8fa5f8e0feee6e4fc2185a9fd23e624e03e9eb0ce157b02b93e190ca44e689b3103b3d0e68dc47b43312edb7e13489858db21c194e263e2898b7253213d3f197eb1d160c1173db2676043878e51c80ef3a0c3b54c7f8f19d6240cb4cb00774eaaaa75156ea52}
\pessHexLine{a5078e081d59cdda74a16c84f24af2d6f1025b9deb2548479735883455266974cddc3b2110d756227bb49fdc5d6b35b72b713e415b217d3424cd05f7c1cc7952919eaeee7ee1c8ad808e8b29eab2147452aea4583afae8b201f6f77ff6e676b68633e34eba8703a61eb6dafb44c8920541b3816e99b6ee65f5eedd689bb9fd9fa8d43917972b0abf83a7cc7be2447586e30e6a6f361bd63e7873be38733a4157}
\pessHexLine{60e186886511d87205bda46cc99766f8ab57a0cb6c390d576a6ecfbda4979c0a0e50ccc8229719d723a3a50f92db990e26ca5c9778bc9cab1e85714039d7fba960d45a03190d128325ae96fd36faa41d6ff3ff2a45deeb958d08912f6a8dcef745b583eef96dc8f229490b5f062c3336bae34deb3141b02de7559e8e7b4a8ce323aa025dbf7ad691674710cf1da45c59e5072c9084a3876ae9061ed086c1dc44}
\pessHexLine{055a9f6c0b4183094b96b88e3381518a79c5310a16a011b3c6153013af4638b8f9304f786a004fdadb5a4d12d9a414604a4115b9f9af73390c8761636ffce114606afb72ff8d5d477945d7a1ae7a532edd74b596bc0ee4e430a2a761188ed3d28da5e38b8e690deaa81eba1c6da9887ded801f5fec7e8e18b7c9a24138e776440529868255d5bd42861c77737e633cf153316a6630fd0c63e908f553e0ee5e27}
\pessHexLine{ec5e8f50aba5a5e52644a71ff51a852ae2b9ceedc6161b8ac836ad8a310c47a4e7f39857d3ce2ebf4d17edcca06e902c6055b92edc70336ec25582d783bc33ef9df7c36134528a681c5820dd1fa284ad0d34712ecb1f50e5e368f92910835bcc25cae301ba62a1d618635b1eb083edc887beccb9e5939e02e64320f9ac8be4e6d0381d74ba7a74130290af8d8b01d25280079812f9908b3ee8a9670404bbc64a}
\pessHexLine{ab4eaf5ae4ff1048656e942bf90ed5065f45c80f7e120fc35d3e4051577cd5b88d7dd15230faea31f15bd92c1c065d56bcfffbdfde9c9b4deba65a34b2e8e704b7e0f974cf97cec99917591b597b3dd7d4a307656b4a75529ba4f55197ee20b0bd5a5ff3a8c5f456f7ea3dad8d9d1eae5f1b68dca3b08361f75e86ca6913d4f1e170dbff48d75e6bb8b9af94913957bc7d65ce84e70cb9d69023cf227a08ecc3}
\pessHexLine{3d4b2df3075ff6a12cf623f5c7e631f8d44486ab6f88bb52e9bf240ada9af977d5df105fa1d0dfbbffdbe03f504b030414000000080000002100ef61cbccce0a0000b621000023000000757073747265616d2f504553532f436f756e74696e6757656967687465642e6c65616ead59cd8fdc4815bffbaf7808a1d8a1c7b3196e8101f231d1463bd91ded2056dad1ace5b6abdb4efc95b2ddd33de280c4b20a37}
\pessHexLine{84167142cb21122071e7bedcf923e62fe1bd575576b9edeeedb05134e96e57d5fbfcbdaf725ec66d269caa9d676904695e95b2818bb3cb4bff49d9164d5a2c1f97eba9e5a7a2a8c5a36c59cab449f217e9ba69a5709c5f5e897555d6e21af4995a444d5a168e737cf403e787f0a42c22291a01954c7371344f0b884554c642d6b02825d4e9b21031dc88749934f8254e976903f3722d6ac7f95522202daab681}
\pessHexLine{b48610b2b46ea05ce0a3462c8584a8148b451aa5a26870b9887121cada3a5d898e4c5bc4b5ef9cad84dcc052144286c484650192252af32acd440d0db2e2ed223e5287a5a8d3b815d084f34c00aa217eeaa4c8488b4f22e1a1824f56b25c21dd45bac6e3ea405bc8b07825a40f17618c54210be722aba16c1ba42b1c3a568b0cad6504ba57773cf1e812ff17912065c202445e351bc3da778e8e1da708735157}
\pessHexLine{612486eefb4c5bd271ca0aa5ab23fc88e171bafca422ed4b59ab85c1a1a7a4713d7c76562033fc1ca3a33f3f04c5a7a4703cb5f22c9d93c3f701299ccfa558c17376f7c353382767bb775fbe85fffc05eebefcb3e738b15828383c66bf82abb0f1501df2f00b1fc2cd448017fd3cace04296b15f17f190096a32a6700afd63cd85bf77dc1979c6c61f89cd8884bbae2d414828d2e1e1a903e0d253ff36ad3e43}
\pessHexLine{cdc15db405827a0da73fc7436a9f07f721f41f781af5ebdaf3eb3657bc5f4d3233df49ecd49841719c92569d779b92055c6bb5a488db48c4caf66ec51450f41df6753f7f5122648d5f946ebdb5b55ea4958bbae029b5df9ba16a271eb25c8532e518e9595d7d2c3e17b284ea5a49142b40ee9240fd7f9111fa2b8ffd564a046b2837ecbf814255e7c232c7b8ee59e1730ac3528a5c330ce6bb9065e1df379bb4}
\pessHexLine{90863e9cc2083724d97c83f6698b4599c5536434155bfe81f8164da453634ec664946de08ad184160ff0ef1a97c2aac2c7ddd3a82c9632c8c4a261f734a87208c190c4b3b6e06ced531e0c98c0ac93849382b608d117eb306a40505a108fc958ab30c35c15e03ff7e3b0f1b326a8d35b1160565b40a0a18599fcec759bae264cca9e3ac0ae1edcfde1775b2857a0b30fb3bae6acf163ef7ae367234fa0436032}
\pessHexLine{a20e960cd54031000cb14edbca4430a1c2441b816124b21104cdb817a0377d14070a1fdf9d7a58b61b3b594d0606e61994d2dd992e98ac0ee20ed0698194083b7a93aaae597a4b25034fdc608ec36dbf8122cd281930eaae6cfe335bb4d944b6bae6f368252afe214654828458a728acb166f75cbe3f9f8ed39aada1d8a85809df951c600f824660f73e924b4d0a5466bced6cd9257e63dafb304c98f063b8a5}
\pessHexLine{2c9c502170b653d5ce7af0cee82dda5cc83462806ce7b4be5410445ef525640aea6394c81bb87a4566da8a3b327912626f93ac68af6b653f4a2b694cf1e0f9e84a2d40c082e9b5919458c84c7e1a907ab51bf39662c9caf31b6cb96ab6863b1169d5a8707695931b36ee6fc6de90b645e0598a8d0fd218d56b4a656ad16f8b74e52fd2ac21720417d51ef476b7f1720ad28205e67cecf482c501a2283d6d88e8}
\pessHexLine{53db76959e9fe621b6a2237733775b796322d9f95eac1ba04f0aab4662b22825fefaf6dfba18251b16a39c372136e277dffc633d8304ffe422bbfbe69f4445db241779c052101cf42955ebac0dca66b843f2ba148bb41044d5da43c6856006bf089081da86f0bcfbea8f76487570565941836a8a134aebf927132a69e613e24b92686c4bbfdee4396c48b2d984a97dd636a04daa46c3c628f01eedd0db6006cc}
\pessHexLine{7fc4f6008b6cc82238fa1dc1a3a869c30c271b51851845880244dbb19a8a208c2251e3fc54d26c630256cf82472afeba5988a1e9038e3c56c0e951e33b22ceec9a06aa8e3cd735329aed135180c1a5db9891773c1fab51f3b4cc09c6ee200a7b5693a59dcc44236ea84da5e64433dd1afd796ec464a966d4ce58390df2a1845c840506311bc8a4023e12a48b05f6c85d339f50b3fd01fc8c4c833f68a1c2ceea}
\pessHexLine{2d5c503254f989bf27f4a3f131d5eacdad194e54e2e029ee8226d60fc33af1b59ce72c260e5b808c887c4b9d0fdc7df5b522d0272d57d11e170b55105a1693046be147664478cbbb9e178d2f50f1a0288b422ca9f19c6f1420037a4c8e40de7e21ee791dbd06579046c79589d9844fb5b28c06e89988d741b908b24675b744bbe3eb4d326ebc3dd94e3071abe699f6a06f0bd8019cef6f2d59bde159f2efc32d}
\pessHexLine{d3f41a2843f69d8b6af3f7786cc6fa3625aa48da6a0593d63431c9cae22d5e9321b7bc3934aced552d09cf8b3e9ae1099910ad6abe2240eff1f8c0951ecb0f29a72ab1721be745cfd956872456ee08995027ab78bdd3e4ef283adaf14096b66bb895394c5b2dac4abdacec35848821394ceb3e1651e7ff74e796a81ddeba1dc46ddfc8a1d20805c08159642b51b887660acf249b0ec151c23760ee00e79e161b}
\pessHexLine{37ead6b25736e3c6eaf0f4e0f5136d772ce310a8ca7ad749abdbb24b0a79992e1347d5e820b32953ed4bc00f75299f2862a35c6a820ee53125a96b1e3dbbcb3cd43b1e34838e6e3dbc41b0a59af55c67e39e64f088249801e649118445dcfbc2ed4b970510caad8326d8532d53ef0e553bc90b81ba2a7dafbef8f65f236fbc57fb9ec2dd9bdf77561ef474082d56884c122c4a9cb0338477f30213a5eaf154ae}
\pessHexLine{5b6333da553cc179686fcbaa3672c5e8a2dc32f8c0d63ad612a13254d6392be15f76b7a7afd325dfc69b8b72bae6175337f0c7aab5a9c254ced4dd3ddf3757f67d79d7f8f109eed026a69b979d73a98e3e49ca1487b697c657a6af3bc067957117bc845bba88bdf54f7429cb44a312d4d0af7cdfc6c71e35ea90de9becddcc336d5d8908cf54db58b16906e8402d8c22fc1c3534e99a38606f8f39ed0166b5e0}
\pessHexLine{161faa963e5d002317c5ef722bbdad50001f36d15d2e319bbb6c62b7b6a6984f25be8ec22e353ee56c8e0e614929c3e29713924e774de86955495d2594afa3786b569e126814fadf531a9d594c731e9917580b71734450ada12e338433b7e4054e3073ecf7281c0cdee9ad5698571962f9080336ca04425a86b968f41c83e58902a5552f8a08dc48fb82485f2aca13f8be84ff7e6d406eb5e1fc32e531f609e7}
\pessHexLine{e10db89f547c21b76535baa8dfb6a382345bc3f0dc11129ab56bc79f22fbd253563ae36470933605cd747c4393a21b92328b6b2bf83b1bc0b2c58d838165a87f50b60d3230973d7b8da140b31abd0699501a93f93c8c399dbb2bff01a6fcbfc10a7d7ef7e6efd0e73b5a391dfc3ee92ecadc2d3f693bb03c9eafe756b72e73012b6a303fd8cae996bd073a3a13fdddf03519b9f8d7b4f58293e5ee4a6afa52d4}
\pessHexLine{5479c77a01ab2771865d3d838847d50eab334edaafdbb068da1c6a11ca2811b5aa143479465988d2e3fe9687f77dfed35ba65c773e765e72a9ebf125b98817e9179a54afc7640a55939b4d253007c8787c8d4615fc12ee5be79ee11924470bfb8f1e75d592efdff495571f101e9f3364e9250752265ee74cfc04bea06050ab7cd94afabdf92d4e6904cc8fc4a6de155e33dcc338c441f94f8863cebf47d0d2a7}
\pessHexLine{e76307ff685ea32d88c3b9e180c6a659865172b626435fc8124bbcf04b89f94730466a8a587eba8bb57a51f8570fc9bbda23f8e30be4754c9ed0883f310bc7f013d5248dc189b9c7ef5cbe2f44b626fd17dad3b6f177df932a2758332e3525fa24ad7024d85754b6cfa9abeffa163b0c3bb977a6bff33d09907440f8226895b5baa951472123d71b3f7f862719461a2ee453c71145bce35dfeff00504b030414}
\pessHexLine{000000080000002100e9f44b298d0500005e0e000020000000757073747265616d2f504553532f4379636c696350616464696e672e6c65616eb557cb8edc4414ddfb2b6e8490ba931e0fc972608010251a09812225bb68e4aeb6abed227e96ab3a764623218150b245422cc382052c59b1873d1fd15fc2a92a3f273d1340a2d50fbb7c9fe73e3b2b229d72cf2bf526152189ac2ca4a22f984a52b1f19fb25089}
\pessHexLine{d0f38e8f6e79efd183222b53ae38853c5792a5b4151b2e6b1239a904a76d6844942c8a441e93e4910677917bde533c2da488450ea6e7bca5754ccd9a52c16bdaf0b478416b9ea6b7abb54ff715f11d97eda023c56d4a6bbd5e799c850994955a199592d722d29cd6bb3525ac26463a17150e986e442a1864245cc489255e3fc2d7d9da8729a286dd29a752163be8570983ca068e3a7788575aec58caf310a2f2}
\pessHexLine{88b64ca864ab530a8b3415351c32ac5f71eb9b6f7ddb141a8478b011ea85a8f991f59d47c6d7da0ab1f814b5a2620b4347492c8d018c4a3262927b352f9964005818a03320c08c122a109bd85ed6be7774ec799f3ee34d59d4fc9cbab8d5bc833a6719af4b06db1f3f7cf2c47f6063f2d885c4f3764c0ab681f3177ffd4627f4b42df9ed4bcf8b38acd2b151c8a3cf119f458ca720d97ff73dedbffd61498b8a}
\pessHexLine{ce70e4ae9bc43dfdf347b2b02edd133a39f58810d9c4bf4b77cccf3d1f40d26daa3c0f00149267637002179ca00bda454c152109a046d3ce09bc8438a24552e1f603fa882ae84e8c65316e0c2d242f3b1a8d637374447769fffa67d286561b9b3588cfcc1d12c6f2be0f4da7b483d59677ffea9b5b643cb2beac40708792de7043887b6daf4f4e69d38227613b4ec9732bec18e7ce183c5d7cc9941f895d90aa}
\pessHexLine{406cb7e62743e224d5d2bf47493cb2ea81d7daea245391f1980d44b5de58eb8f062d67860e320b48e6f65b399520c50968179674b924b80e41926f45ce69ffe617bc07492b2b7bffe6d7157d12980f2e41fcc7ef9de2888728746ba1f3be82f79de40103f3aa91a68c9e1960cf49d7a6e8ad39591105c8b8004840069cafdb2cb33cbd67999163480d99b1deba6480b16461c2f298db482c06b39757e3e14859}
\pessHexLine{1a76e65c4f3e75e06d1a9bb6ee1516792cef4bf8b1d539bda4d38ff1f516c7b2c7a8e30b6894405714ceb93bfc489a6a1c98afa618c9174015289d7fd853223802fdb040a22689e5646599b626677ddea8296a2e774fc7cc9920ffbf8716811d1db796f47198fa97a79804a6ed4143b2eacd3a3f9c22a8a040da561132f464534ed063695dc1603a1dd1c34ab354a8d636d8be95b9fe5bc2092e5daf9fcca1cc}
\pessHexLine{4c3e66fbbde5f4099d756c539d8860e8d58165286eec8dd6aa8b86da7983bc44f7c1c9acc59a7e77460d903970dcf6cd09dd14cdd475ac98daee7ade882c52f3cc55267395a145ae7a4338a79a5643fdc1af3ec6c0d5a2793f9f80384e2b04202f144615661c6d659159446b8c9c11563b9fdf8965246a2572ccdcb7d0bc18d0bc9cb5fe1ba0458b3b0192fbd73f01b86e1efc6bb82dd056047e7b80bb9a6bcc}
\pessHexLine{b52b38281bae1fcb2232d53723182b72ac88669c8430a09ddc8d35773044103c8406546e4db9a1285cf086dd09e6f3182b8d5b6cbaad052b97b0db0bf62a944bae8a6e3be996bb7eafb24cb340766203fb241897a0601078309cff74aaef5f7d4d8d99bfcd7f1aef46fccec973b5f348e76e47fbac37af6b6eb644ec1273717595a1e3e38379934cbbf425aa6b68f80b8cd6c6763affee6a6ca0b39678537982}
\pessHexLine{1748965caa29ebbb0ad6dd986eccab6e134876631563a27720f42f548e7514fe1980bb1de87239b67d98582b8995bd90d38103d75b0c1d5e4da6ce13bd51581d87c9e31c351a7a244c9af79753f77b4e93ff73999362ba66be392dfc9acaeec7dea1f276cf86393f81dc4742e7b5a1184e0e4cb4ceab59115f3d3a303dafd6f2101f9788eface66914dcbcdb28862c45c699a9894f60037d7aed560d39a6b61a}
\pessHexLine{37885145a6669a79c2cd96c4852585f0a551d0ed886e3fbc2ef8729b7a1ec77f9c037f38fe06504b030414000000080000002100a2c34f39610800004218000022000000757073747265616d2f504553532f4379636c6963526564756374696f6e2e6c65616ebd584b8b24c711bed7af08638cbb667b7a1fc7b5d6d8de1d31423bd2a2dedb3094b2abb2bbd25355d95d9535d3ad65411823a49b31189f8cc018}
\pessHexLine{6c1f251d7cb78f86fd11f34bfc4566d6abbb76661784e7d053991919cf2f223233d7499dc92058d78b4cc5a4f2b52e0dbd3899cf674f4559ee9eea528e2eee624cbd1049a28ad51ec1993069a616b367c288d987aa30bbb59cbd287572075d25cd6d642f456c541c04bf3a97dbb5aee40579ba4a6241174170fff827c14fe9641bcbaa2211c7ba2e0cd4a3a52ec9a49262ab34ad9dd654caa4f63b5f6235176b}
\pessHexLine{82b2da92328d4c28d1b95005a98a625d54a6043d66211f7c94c976333ab992e58e62599852644126af64c6b406db2ad20584eaf58ef492a48853d2a55aa94264905da9a496b4540b59fe82046414bf653bae64a06bb3ae0dc922d656cf5c5ccaca6a2556ab52ae849150c11ab9808909eccb327d4dcb52e794eb421b5db07abb19ec62d53378cb31685dd2da3e25d0fbb5cab0a2ca54b4a94561ea9c2a9dc1be}
\pessHexLine{59707c3f08f45a1654c11c78e0376af5e95a96c2e8b20a8242e4b25a8b58f6b1f159e75dbb7388a93114053e903e820c057008822b512ab1c824bd7af31dbdf99edefc408fe9254075f49ace3dbee8cd7717bdc10f17ddaef3673256097f9e6c1cd960e2fbfd09ec0d74aecce146550062c7f4519148589420e61c5d05df5e2b9352a22af66dadaad40af671ccc4426615e57566d43adb35a1935be0991104df}
\pessHexLine{c2fdf0494e461b9139eba3b5339f264b580bc36fbefa23940de97140f8eb5182a22e68eba8fef36776cf935ff2b6edece1143f8fc2909ed84d444d36c6a24c98f068c008929ed06207da545c494a552e56d20bb47b3943eb425dcddcca7b08269a1cee5f86d8f6dfbf0e96c0cd8dc02e6cf521b8cbd0d67e55a80bc82c78f2dcefcb651e598e53eacd30b729216765248a643ab48209bc87a7c8be2462ba0b4b}
\pessHexLine{d366ba2eedf8dfffa2126e2b35dd7cfb0f31856f6ebefda7e7668368e7d964ec5c95bf2e57c4d09d2d914e1ded3b719908e7b7a9e3c036a782ca65e668eb02999e0c42e6c084b5f29aced3a11338c88d916cdaa1e32c85f3531f1976d385677af3d51fe813616655bd8880e1a91de0238a759e23559008fb09dbe4f1535f158719dce46e102472d914c28fe58e26ab0ee937bfff5348930d26dc57ca9f0fe803}
\pessHexLine{da60e020173aa81056186570df0a60fc196dbc8a3a89324311a51bf69ecddc4fea1ce5968b9c2fd8640b7635a5eb5219832a85f25f4a2ede54085383e2b8707b6ca5155cea058aa9cd5a56dff379ca75952632cbe8b4d1d9fe63049fd2b15b3aa68761d0dff6dcb68be1b649eaed9a0c785b9ab0e30a8b3d4bba47e9ec8adddc94913ef7c82a5ed1ab9e90d710c2c3c796c5cd377f03670bc5bb64bb4cf46279}
\pessHexLine{dfc00e2721a59bafff3ebef0012b30a830298fd399aa9e9b2140fbf2a7036e17240c1d815ae768852eaedcbe4bb9a915da1a897aab32c5a14aa55aa586bbf7d2f6c9c5ce7664205dae10d24dad8de2228efc27c01b222c6ef783fb5c2dcd2838f7e236eed2ae3ede16d48ee2d40577628b28403de24994084460c57596ee03ef56506622bd8c32697fa16f93b3c8ba88a2b0953c4085d5992bceec119224ec20}
\pessHexLine{d4f88619ba43cd81035e0d1cf0da03a89fa7296fb9f9fa4bda4e595bccf28623acbd876b2c696bebdb50c72e1942eb92c7d60b89ba824722b564c7700d434980c1563fb00d4791e7b0d6c16c3fb78089a83db2fdb8ce19819277c38775e110fa5127b90fd21535629943d73e5de3d9125262db7988ddcf6e7d423bfc76ad969d21f6bc01ee1754577c741ce97296a958f3e9a66b5cdb760ed1e5a961d6b76cec}
\pessHexLine{29e28bbd1cc041e28bd9232e6be140e7cd96f71ea2738525e2787694bbdb2977e36187a123f5062ab368306d5aedb637dfa1a457353e75a7bfbd32d101dfb5ae3bca425beb112776066afd5bc00fe01c80d4a9d083e91e2a8788bc1362de22cfe32e74a1ff1e86b9e0c016dca48761cd1d14ad89168ef66b1f92e703455c9bc7dd2182a8aee7cb8daf80cc8f1b4b73f23b20d8798206d8acf2218e271ebd580e}
\pessHexLine{4710edcf6443170d6224ccd0d49a537bd235ef6d83738410c6f75676fd15eb0c8fb386174f36c7b1927b5d148b2296998538266f2f5f976367ae1fb970bd6fa117f52ac7aa4cf840c8e5ecf4b60a47dbee86310a529af4ce97bc1796b4b793b186f12e95259138faae5bdf03520c427419f6263714a462435be112ed09b919336113a2cb6101ea5b3ea5b172d4c0be3389fb5391a902c76b93baa3d0093f330c}
\pessHexLine{4eb7f639a2548bdab48f00f93a934676af1139bf0289d2df26065752f71012b99528d3d7b2748787bdabf7de5dd9c5fdffd3150fe1b477af3d0441c81c3c70069487f8db87090ffbf77489eb817bbfb0d68c9f0f1a10d9b63c203ca8d136ff21c336f0893d30438774131ef2bfb43a0e39f79bf7c873c2de456fa98ab6fa05fe71c3bf7fad65f9f38a0a1c98f3b5d91d2f9401f0562a9776bd4116bb1ce7ebcf}
\pessHexLine{f98ec38adfa3879f0ff0d30f0e4aefd83de40146ee3ae16ce6b9d3770cb4bb5d79c96da48645d9d2bfb5143acd0467bca84c948a6c79a0247f728b3dd0e8d40e796944b777d2a6b9be60a9a896bacc7183c19553962a4662226ab9aa24df58d9eb89c4b5fdd83f20b9b739f63e7a844a860f491db7c8a4807fca1abc3aa3393d939911bd34fc4b938667360dd99e330ec2dc67e59c076ed3633ac3197c6e69ec}
\pessHexLine{4c736b7489f9a01fc35b5c7664d94c78756e139161de0691bb9d1737c83b3bf7a015d392a0505b6b69c2e77ce0b59000f319a5f3592643bfafe572da9865a5fba6bad69542ee29d3494bacb12c683ed4a7398ab42f203e7dac74e8825bc6cdefbe84f47086d2de4a77c7867da2534b55b652e3d6bc0354535be67b25dfa9d1d81cd3847b8c1b325f98114ea94f720692545ff7843431ba87af9e94d0bfecb44f}
\pessHexLine{383c187dddfd1f504b0304140000000800000021009745b484e40700009c19000027000000757073747265616d2f504553532f4379636c69635265736f757263655769647468732e6c65616ebd58dd8edb4414bef7531cc40549c99a7611122a2ca2bb69b548b444dd958a58056b624fe211b6c799b19ba450890b84ca1d20f106bc03f73cca3e09e7cc8cffb24e362c3fadb65bcfcf99f3f39def9c99544665}
\pessHexLine{c23d2f2f67890841a4b954054c1e5f5cf8cfca942b115eb0344fb87aceb52c55c875dfd231cf347f11cb849f495d78dea7577c9d4bcda7e0166b1e1642669ef7ded15bf0364c64b2c9642a58023c0b65c423d0e21507398722e6c0c2a2c4a97013d2de9c4591c8169e774953e55a2482a90d4462210adc9e30b5e01a72999709a34360b60186dff51173942715888c847bd58133dc9df06c51c43e5cc642436a}
\pessHexLine{5c01335966910651684844c1150ac0a547a444215e72c8955c28968e3c918549499a99b5a1e4f3b90805cf0a5889a8884730e373a938949ad6905d11b90994f3240de17cea7b47ef795ec652ae7386c3c6a367c6f6cae92f48a0f63c99f30c7488bf2238158b2f72540f4dd376e20c352ff0ac317946d79f8fc96052a11ab0b2ebcfea102be429135935726a5d71865a7635818b82cd300ec566a2e45ca0d7ea}
\pessHexLine{8127b84c70e5792f99126c8653df2ee1215cfff0db6bb87ac6bfe24ac272ea79ce78f4468e0e41af31f26e3023cd0791b5e0217c2e740103fbef2421ef2c87c3213cf400ffb8489c9a2d5d39161d7a082714bccf4d98a1928a631b14a011c170d51232da5266d4ec1d194dfc94e501fe8ce049991940fba14cf320e2f3dd16e5a4b6711bda559b541be36ca982817a3c7248f33b3be96c18cccb0cd670f2090c}
\pessHexLine{d6fe8311fd7becbf448492837f1f926bae7ffa1d22df021beec1b23657645169748608015ac438f41d64222169d615fb75989a0da1cc346ab0c6048971a7d11d2066e8f2784d67398d82a4707346b6cc920d5cd53e2429a35b6c762ed7656a973b71009f65859fb1e2d14c07f8eb8ce9c22db5469bd5536005dc735bb2446408463479578c56cec907c1ae4f6d2760070829263760b8233676f2f00039aed989}
\pessHexLine{dc56d82288fac216911abb411bdd8ce3f66107c475b537a48db6b7c48d958b14cfe5d181443138b7dcd34b19b5b0891dad9c7fde4b1bef92b0237830f44da9eab08875cbb6bc1174c8a5f612cb9168a39633dc80d170cb97f5270261db7dcda7997cc60a1fab54f00a29d6ca7295d3d483114815913f37983f6624481cb5d98a484aba21c28c5ac1d5f58f3ff7f2b3f58859354ffa8273603e6d47674f66ed89}
\pessHexLine{15669703cca02768b88032ed1e1cc3d7705e87cd425ff540df1e68f7d70b735a583970d2e2e5a5a35e18345eec02c57d0cbb58b9e1f3510faf996c88f35a0b72654736118bb169305122e5e74cc7161338897203cd93390443bf500cf37f4008d1e50c67c0f7878d71efa0dcdb0a501b4be84feb773cbccfb9008868b432ceedc9666881985da8c6f5bb0ebd2395eed441b574e06b6c054da2a073d23209e43c}
\pessHexLine{c03e355062111710208036d8386a52045b99e16de97d1bd1b592bdc9ed56c2ff4bc94e8918c62c5bf03b38f4dd83da8ffee8075e8ba49d9730b02382d4b48f1772b9e2ea205e9855cc308829c596e63c8af0ec1f938511d34715c708a273fc4d473814590c0db699ad9657632b644968d40af61e61d8c898d103d8568e6c81b5088a9524ef998c46f0baa34ef0c7ecafe99ad660ac46d0fa987e04462e3cf808}
\pessHexLine{64ca178cae614730b15733ba07ad6c578fd795ad4bd7c8dd5e4c6ce90a23315530e0f5bdcdb3d730d76fb22cc2abd7ccb0a4bd48e14eb3cf5cae4aed03de752a5cd019e85291e565f1e2c08a713b2eba7751bf2d7d172e2a789f73c3032e35da95e5430c574f3867f8f3fefd3a84092f6c40fbe4756bc9764e54884291f1b25e5aacd04682e53fad8cb7421e7f1e0c5b5832582bc3705a41a655834e104ea80e}
\pessHexLine{57812942a8653d3bebdad6ea16e0bc5ef4eabf2963d44c9c634a904d7db65afba8630128b3b94ca23d58e973f8377c736a03e9d8f6d06ed272ec6070e7483a3f191b3068f76bf675e9dcdcb5bf44275c6e727eef357c3bc7ff7f8944f02b7528af1b3e8eb80e95c8e9bee1dae8b1a9c58ae3c17411a95e0cfc71b31225cdab146b9c3b784a79cd94db782193975cf9555a990bce7208636aa8afdffc0202afac}
\pessHexLine{635fb148ac41ec6aa6aff6c86c6aee0b935b3cda3da1386ee7d16714d4912b198a57cb2e094bf482e5b7dc61d7ee58271a415527782ad74d5fdd6daa773e1dd45f72fe24dbea0bccd0cdc785de167d6738292ffe8788b6daeeedd7207f26d793e63dce457ce82772718cf81da33804baa6b92af2c439db864ceb028c1ce072df10cc73b63a6b9edb4cea2af35475290b2c4dd579b8fdcf3f8ce4fd1b02beacf6}
\pessHexLine{d817164157eeb1ef3a410e62386d75944f0492868d177153999a3991154ae2cea0b5d21095e5303fcd55ab05dde230cb6c4152977bf294a13d6b836b05fa1f643ba6a0bc5b4c69b345ea5ee61a307dc355c693ea768dc5fc21d90ba9a3115378e915ebfacdf798ccc7f6b909a5e230ab87efc3c7b8530c2dedc539d754d211141739a3e727464c866bba3089ee0ac601de9cf882ab47c94252279afad68a36d6}
\pessHexLine{e950541c9534ea748abb496c43e256b50f3a057d4c5f7fff846e49eccdd13a99eab54f69c48a6e1c83b008aab62bd0d868f29d673d33cd476b27374da3719835b0e942e4cac6e466a2361d6c6b23f965d86a5629ad6e382168ce1ed5dda7599e49853717972bdd8e2221a9ed37e6c76b1e9686004d1aa011784db3a660a714e05fd2bede9fd2fe5db9e1f0dc10ce4dd7b962de66a513043c5dbdd366fa6e0c69}
\pessHexLine{e8c0351b35cc9aba8d97c03dcffd7f01504b0304140000000800000021000bcc719c610f0000753c000024000000757073747265616d2f504553532f44656e7365416c676f726974686d42696e2e6c65616eed5bdd8f1b49117ff75fd188073c91e3649703a1e4f68e2cd993500e12b12788b4b2e6da336dcfc4f375f3e11d1f202140518e27401c3ca1e3e1a43b24de8fe7e33fd9bf84aaeaea991e7becb537}
\pessHexLine{9b130f4449d69ee9aeaeaecf5f55f7c6a95f456a9055d328f4441867695e8a6767e7e7e3c72a29d4a3689ee66119c48fc3a20c13afbc7ee4fbf2b26fd0397c52fee3d02bc33491f96a6dcc4f641944e174fc589672fc5e08044b9a3218fcf042d5595aa889e01985221a83c1bdbbdf1a7c5b3c4a84aa95570175e1232777a76122bc348ac20286892c4f3de557b91a0c1e8942c659040381bc080b511053224d}
\pessHexLine{3c25c2a44c451928e105ca5bc0d3595823c986e3312e25fd17d25349396817003ab92aab3c81d1611c2b3f94a58a60f853a0965f868522b2d22b2b19094f66190cfca8924959c58342c9dc0b442cf34501fb8041d18a86a7555984be1299cccb44e58598a555e28be98af9824d024f224ad345958d071fc014a6052b204f5a28721a299148600fd696a42055821067791a8b0fcf69c669e5cf55f9e17870f7de}
\pessHexLine{6090c8581519ecb14fb7a721883dcd54220a2fc56d9c86f3a799ca6599e6857ed1ce82c15bec63a781b554364c669080a6d238e36d3586b0848dd1935f3e170fc407ab4cddf9b5b8002b2ae1a3783e1117ef87096cf569eeab9cbeff344d549c952bf83218f86a0656a240d2ea9cec430c176a05949e8bab977f1657bfffdc11436d39f0501ba778eec0e7677a960f231f9c0c84a122703acf18a38d89e1d75f}
\pessHexLine{89ab4f3e175f7fe53820c1382cbbfc59fc80210ec000d25cc55daedc822c603fde86b5a0510e7025c43080cfc3ee1e918c9ee88c5b633e019f884100f548ac1cd8224dafc5d5ab573c183e7e01a4d71ec0884ffe418fbf20c23510c29fc0c309d82c5009e45289a0c0efcc07ef67a7ac3a6fdc048255265c47e0e602205a40f490e0bee033171c346215bb387822aa224ce6b0e401f2d68bb9daa9f693f4c1f2}
\pessHexLine{051b564069013334cd9af4c4a2e6a549285be98985d113c8fde55f36f5d3a8a011bf2da90edd91d82238cd89eba5790e7e768d9a0258aa3e5cd061f2027d78a9dea8ac1f8873d8df8f93174f13bd8dab977f6a889fb32fb39c80f53c05d9056462f0b76e8db766e5c0d861d752daf54112b4951a8cd419c7592eae3efb32006fca67d1d567ff6c68ad0ea3b56a69ad46c8d4b858c5b1264859433ccd30168ed1}
\pessHexLine{2ac620561013b34b23c7652e93a259d6c1e479573c8234a4208980821528a1d0792aca95f45790924a0561350a3f86f84601f7a100ed266a0931142da010690e793629cabcf2f05ba2c60252088653a098c2b8263ef6a8d74f630919a213b4745cb7e3aae51fbc45317c2efef337ad3354d88ccd9fe9c116126d27963c355d16a63386dce9d3181835ab12d0f4c93b9ad089a0ec9b90e5081541eeb6e3214a1b}
\pessHexLine{9fe15b2dc2b3ba843486f9291245a6bc70167a92d8ac0a945b8a124ad081340fe06553c8e6419809861b16245917df0eb1f587fc5d825a57099266623b22cd214ecd2bb8990c0f63fda631742dc7d53e7cb38d01860438c24e57f82c517a20a62cfc8eb158672b9db56a138d8d1e2c5931f775375336f123bf14173c6bb42ef211f88f72d5476ea4662538313cd8e5fbeebad72fc0df271ccbc505ec627203e5}
\pessHexLine{6c0511b7ae9da0a8a630c9a4a53fbc345ad104d95a874be2431bea30c06f7b487d6934b41c1fd9de8fc96f393ede7c7444dad6af747ec46727fce9b8d1df74e57ab28050b8694df01652de410a9e08093f97c4693a2d899dcfbe445de2bf25e81317e6d08d510927e306dd703603dd9bb99c33c264965e9731d86a6034cd6cf7c3460f118e5ec0565a3bb2d884e77ab5e57750e3daba4fc4524b8871849ec400}
\pessHexLine{6bc9a114d45d94c27cd35989921fc8856c416f607c34426646e6ebb195ca1aa6b64bd892eaf5c68f11fa83b6f6d2f2ba3b95189ac1967d8cd56aadf8f2b910d9a8c0283aafbb53589c5314f846a29d8513873b9cc4193357270252b34288c84ad1e6ac8b2b1afcccec8d376bbef790351ed264fc34d71ad39029a8d7ac7cb969e19a2db46d57d520e6820cb55e33d43ec77b3dd77b3de77b1df7ebec6bd57140}
\pessHexLine{db05eb55975d7823b30c8cd1c2e6b330024086098107617a9a415ddb38d9bb2efed39ed4d031da299a87c63791a1e10610efec06a6355edbf557c75e43d3b3780d6339572677ad46b6e73311c3e5611ebfcbde749ca90bf88f9667fdf6497073b2b18ac5e62cb317266bc5631b46707834bcad1e36422e10990002f9ebbf61092d36cb903558daf4b640d7b8e00b5884c04ac162a2e7ce2213f8b6647a0c67ca}
\pessHexLine{ff11e4f9122dba69207d03314ac726dd553aa3fe13fa96c590c6db35e2ed7d2218641e83d36f14b4804799fb4de8aac0f4227f177f3abecd7371448555296a83b7369a0cda9a3ae573958410f530e6ba32f147eb49a247cb93c17a8e82e521fd54ba8690335842481e0e58ca93c988ca2edd45e48e5f165585596cd5141134797b43eb1add9f8aa48a75670fdbaa6071097dc6aec5a75864601f6fb8566970a9}
\pessHexLine{112953eeb4dd9e0dfb8171506202f734d232a6cbb0c4deceaf34d223ff0073c9aa5cd192cd53870651a176f20e9b492c33ec3f9bd834d402a2791b86d7570969ae5bfbb382e6d06e968e7352908c7e2433b145544e3b9b164f71f19432cdf53c384e6b199ef402ea2d83d4629594da3602a9eb7590ef324cab02cc5302432b2cd739333510a7035d2cbb80f8f0064c8346d9d6b769f8db489c347a44cbd82bf6}
\pessHexLine{b0b9e09fbd4c460f64b36183d96d283b23d42d59c80e1be9096b546f522690d329e81ff38eca71b1462cfbb7b0d34c7bedd5abdf753a89237ab2ea3cd9dae7b5acd50e6045e5794af90569098f62a6721a4621e42c48e8919250301cdd7b0b82abc0b6d20a9b26b32ae2e5b65a2d512d8adb37dd6170aae76041a173c7736a729e9a8c880dabfbe2ed960c4ef2f9a1ad5a1ecf1b7ad0a3210b695dbdfad2e4b9}
\pessHexLine{963fe4e9ef8eb8d7611499799d5cd8d40f472dfdb7886a23d41b796edb0161b4ebed8b1dfac37d92e6b10b2b898b6eb8028ce68dc8b38d154c36d2804667baaa7bb08f44db387d1b2883501a4b81d54fd61fe09e81d5c020b216ecb740b4460c0b3537e3d1da06a54460d005f1c3eb51bc87cd6c44910bc719ab288c076bc0bdcb1063db2a3edd4f7860110f4cd8d642e766f310f0302de0c6a98f451070cb60}
\pessHexLine{09e505951a0126e13aa63bcd5ea63988643e470f6e39d08bdde93aae25f4f5c5fc70898b403577f5dbdff4b1438e3bbc6fb6d675605dc6a11c88bc0502372d72b20eeb956f9ba7e06aae373fb83af53441cddd9a1c213841fc01a6b56c784d292eb621fe1ec0e931e27c143547d1fccacfe525144f8090a3f452d14933c20b556751e841b981d8f39e3962b6627c8337359d47658945c9be1dff451b7aa90b4b}
\pessHexLine{4ad60375bc7a7d348ac9945e9bce0e7e319def9e93e89fa917fa60799c9b4f98c31778ec063e34e8266b8d54d22e0c31e8c220103a2fe86014163a8cb959b8b5f36d8cd7237c5340d0446ccc410962ae19b49720d63232357360889d9a3b69b7a3d43d126faf72391766d2dfccae6f8b6374694be3d8398e658449135f2dd02f0f350848e4455ae59ebadd747e8a574b9e9878310c9ef0c827b4e294f63fb498}
\pessHexLine{352369cd69d3fa0ede83174f742eb747df6dbe52ab01cdc169e97cea98e9538a20f0f007201f5a96482dcc727780211e5a06b92a02ac7af70be61d22f07e78cc4b34970186dfb5a0c3f1f7bedf050fdd2060d9f382023098fe5c3a7b8088481605942e11579367966191d1316c15e887ad2fed05b2de34c46ace7891691b671d5b58a32ff09cb3e78e35352b4cd9c283bc2451d2b473dcf49928c64b1939562e}
\pessHexLine{e4c6e0ce45343471193ae07d2057d5a4c42d5a63ced907c0f6b5c58331b3419a3cfeae6be5bc5d2ce046201b27298dd7bdb3026f6c584dca628c8937f4f58603dc706bd40638388dcc63948209f42e14159012319fe5ed8e280e718839430581661cdaa7019d0ee8aea198a521f6ad52eb5cb50971c627d6f1f41d310c67c62940ca67c8072c96eac3e576309d26df773a20b4f1a59ed4d29f5e86f460e3dcd7}
\pessHexLine{e94cba95b463d99846b816772d5fbaa3bbb6fd4dd4bec9d546cf1c7775d6368cec8eb1c6621b8b044a1f0560176e2462b0f0140f4abba8b9af98dcbf49d1e416466307723693a074cddac72a4fd779e3796e82f706e6c26d0c51d574f8700b28c60e2680ef1461e224655be7536ca0dfbc04560929e83ebcc2a6a817c80452d49add1b6fb865263150584dbd75bfd209d66d9943fe3b99684428d036be24c20b}
\pessHexLine{9468bbfddd74badcc1fae75b9e32693096be378a909860560baac0bde9820c426788c1a06f414152e20123aedd4157aa5de0306c65e188fb5d7cb41d449860d52cd4848fcd329d4feadb321dcf808ff6acf137266fa9f17598d8a796571f598732543cd2dedc748635efd3644b05cc720b3c2d2fb2260d9c4f819446c06033710ab56079197acaba90231864e1754ea326e53f14547ae5a8d482def1f59da60a}
\pessHexLine{82170797407b3554775438906bf066651f5cd609e7b55099b9f47488b9b0945310f01452b41760aa98e9ebd569e2e58afda2ad4b48d12c7ed5d625f34ac2fc52759b81ad90bf9992e4ff35c7ff72cd61b95cc7b4af05312dced8e23ded959f768d11c04bfbaa0143194edebde572872b869f7ba28b6b41b7858677739b87f300d91df5659d89398c371078607708ad9e5af044636e179b49ef39cd01c4cf6514}
\pessHexLine{facf765ffceb38a27dedcb3e85b8a50b5d7c3b930e153a271250c46515fdf28714739004d6494dd81ae13144c289415ce66932b77eab62eb7984a6e92e5106373966df7651eefa906349d1f82945b4afffd52ac4b2bee6dadc0d9bfce34b4556343497f04e2014dd6ae3df4afad9c6e9b1f51b03cc28ce02b5d38f63587bfd7606512543e9748af99a86b96ea32b55149d69df830f5dbdfc238c986c5c67a39b}
\pessHexLine{6c19dd65e18fc7f4057f36d75a34b4d97674015994eec06dc29d3dbacc9ad95866ae5606151156010dfb4af72ad0102da7761956b7151817df684cc3eecdd1be9eb296440d420e5273b57cca10d9ee4686897611347e48ef25b007083a49a9fde85710f3a471d01d4dc83dbd6dc3cdae6d35bf4177db01c082c5cddc8d2fb3742973af7b20baf7c78a2ac614c09662ecc41d6c18c97a0dcfd63a196ca9d5ad0c}
\pessHexLine{da1fc3ecbb7b5b43668f4d21b96dda589261ae57d0b008d7a49ac62fb4ec98ae0b9266da77e00b08d272757b820ba6380ba3a665c037f4809f49b7e71e190c2b59f6baf0d3bf0a88d985ea7c3bb7e480b2733f42440058785ec107bc870a0037065a6b174c2d887b73833fc09ef7b7e543e1d64e2b7ed3106c9b9ded53f8b0a1ed07ab2656cc3db830dee978bd2972af24c97bed4d923bd36493201f5ab9f1a1}
\pessHexLine{3e6cece6c50eb79cd4062af1e9bf6dbf42fa5f504b030414000000080000002100c8d22f51240700000e1600002d000000757073747265616d2f504553532f44656e7365416c676f726974686d42696e457865637574696f6e2e6c65616ead58cd6ee4c611bef329cac8216432a2bd3e0a516049f6c20616ebd56a81005928831eb247a44436e9eea64603db40800441720d10e414f8e243f204b9c76fb24f92}
\pessHexLine{afba9b3f339ad1ecae770e12875d555dfdd5573f3d759377958cda6e5195199575db684b2fbeb8bc4c3f97cac8d3eabad1a52dea2fee65d6d9b2518745cf1b6377495d4aa1b3e2a52c552eefa3e8b3d7f2be6d8cbca2206b64e636883e3efa28fa05bd2a2489cc76a2a245a9a8e96cdb59122aa7a6955ab028592d32497810644a755d495a96aab4928ad2d846afa3e8159e286b948271431636e53dac92e9b2}
\pessHexLine{4c1a439558d10a5ebb252d4dd36958144a546b539a63f7da8a05208211637597c1ee8c8ca8db4ae6a485bac57a2b67f44d2794ed6ac2f6bd7765762bed8cce1aedfccf9a1a72384104e7da160ed30206b28216b26af0cd36380b7b18b0a6667103bf537ade90ee9482c6912d6b49ad967569249586ddca4b1686370e08066b21d97867e4b2abd2e8e8e32852a296a665b47644ecac54637c23c0ab265258dca5}
\pessHexLine{f30cc0ed78fd0a586c5b18162f1d6ac3567b5c79c541dd6b03022f0ac426032f1ee569742774c991a36f57744c6ffefc8fef995a47f45cd84e43dbc5aed1b9d4c0d105bacca5b2a55d339076a45f2bf21ce80258a1d720c935c825754ac03597cb41eb25db8bc35e09feb9172b7af3b73fd1538018e38f5db732cd84ce29f6ab4942ab426a1911a2ffb453a4e9f884defcf06f9dde896a468b35985db76f7ef8}
\pessHexLine{0f244a75b75f4420de1c759d96e699f50a955cda39b468ce2a7a59e19d2eaf8bad970e96a7e5bdcc8f46f61a97aec128a351b9b58a54c02f975903f066a4e41d3014941548674552757530e230528d02f391bc2e188c9858c2d233a0d88722be95eb09607ff93b20fc31a178d18319df1b3cb2ca04b8f866c01ae722624ac65fb7cefb20453ffd9306f9e3130789f509cd878f9148add092450cb113f726499f}
\pessHexLine{40ac161687778269d6545569d82a570a2c7e47a6e12c14a5a693dfa27e69e9f61ede264e48713263bd16ad5b7e5805530f32567fc73528dea0d22a71a7228a972ee8b0146b600eb0cf9a0e7590fd5d84c3e80461bfc4fe09dd6ce835acd7a4206fbe5f3d49a208216e50561e0467ae258aaa341f28480f62efdd80ea0d9d8caba776ba80502dd650cf99e8c8ce6a4dafb70dcda6ca5710ce8481d74586fdf7c4}
\pessHexLine{f960647dc68c91d42b7a7d288a3d5e57d10ee6f77d633f969968e9962e7ad05e3f97bf97baa18bab80df583d0f527d104d6bce6d8ab95139260e0fee302f347aca97c21469a7ca65a35d6d1f23088f12baf5a47294626da01158c609e58fe5ca49a718049e01c81f86a583a84f2a2f9c3ee931e7cf08f1e8b4b04d8dc885e4e275c091669530befa073b9f5e0d365ceccca69570f4470ecab5f922e993663ca5}
\pessHexLine{ebdebb5cda4361938602e835b9384f8dc2ec0ee7e9f878e4adeb7cceda60eb22584ba6291a58340f33d1fb9329eef9e84f10c49334183ee9771a3aee86dcceb40c1ab36d558e12a7cf5664c2195cbe6204d2c4c517f0cb7bdb3327e431d7967837bd92914c2391fc9cb719bb1eb139cda30dc284383dee207f4627f9d33bea42b4d3c664d7d9ded27af530b40b2ed1ef5928e273f7f25f21650bf7f5af7ff469}
\pessHexLine{8f679ed128f67f4396f7490e194ffb63f26931eb7b891bb5cfe1951d5833d275f4c66d11281bbcc000f4239d27072877160e7c3eb04ab42d08b51d8e008c9b862cce1b483252f0bd19134e3a35c41fbf4d3159159b547730ccb0dd6c8b6d57617842001c2c18d93e99918f538aab0f5df829ed210fb77d3804c5e86708df877037b0da0d87e70debdaedfb15a1884e27e53eb6786b6a5155477c1999cc83e1be}
\pessHexLine{b3672c44a8de62c828f871e148f529fda19f92e25b3a236c04436a9cc0dfa159964b98fb15b8f81b1e8a0aa9a2beb9b93a37e9fa675d7e8df2ee4f24aa73506ad8ba57fa0a9bf70919a6f5f8511373e6c360264995fca52707d166c2c43b2e3d2fe58dbf3ba7ba7f62af90ce482dd89015ee8adb5d6c12166e83de7ab1483656a6298eb5b14e215687dbcfde90ed0e970f24b3a0df906ea798f45d29707bf7e5}
\pessHexLine{9027dd536b65ddfa0932ce9b5a80852b5a24b4b16b283395ab762158f15bc63990867e4660515095e14be514fda98790f9df7f377a2ba099050ddf8f4c8b4bd9bc5c1aff1b86cf7a2885df3836c704bfc71c5bcc37e51eeb918390df76b80cec74386a757927accfe66559316bbf3de58e836beff7189cf078ca79190f4167bab84e744aca95c24fdc3d275ca0e8d7f4c47d17b3de9e20b545c3c3adf203f3f0}
\pessHexLine{6ca3eec640c6871dbbdebe3d83920d06be6391d920edcfac305b0c63666df3aa12fa5a7a36f856b435a644930634691dfcb610776817eeace1a71daf34c5f6e281160f51bdfc8c7f529bcb6fe6fc6b46f0e58a44dfe41c3de77593cfd1f6fd4bb839eddace05bfe9e36e0cf7664fb5e17f68dcc2a676d500c795c37205f806be8d93fe3b15e8e162457ba7833d60b89f71a668b8e3ec42c42f4412873df4dbdf}
\pessHexLine{ff01504b030414000000080000002100f71c06bb310b0000fc2500002c000000757073747265616d2f504553532f44656e7365416c676f726974686d42696e506879736963616c2e6c65616edd5acd8edcc611bef3292ac821437b766429400e6b6f90ddb582181064ada420401613aa87d333e40e87a49a9cfdb1a25b6020b7204092a373f0217982e49cbcc93e49beea1fb2c9e1cefe050810c19649767775}
\pessHexLine{75d5575f55f5785dcc37990ccacd2c4b634ad765a16a7af5fccd9bc99732afe461b62c545a27eba3347fab442c83e067a7f2b22c2a3925bba892719d1679103cd9fb41f0433a2ed665266b49b334a7b8c86b5564b450c59a94b8c0bff90a237545229f93bc14714d692d95601154a7f14ad655101c1575c273e7c53a97554555b151b1c422256991e65841a582ea3104150bdae4e9a2506b2a8b0ba9f68ac55e}
\pessHexLine{7d51e8adaa49f0fc5caa2b8a335155692c32aa6ab194b4a920ad4e24a57955abcd5ae6b59c9370c7ad8cc6efdcb1df4d82b798fc7ec3b28c84d4acc7013690ba482fe57caf3dc951a172ca706068f7ee8d142a4e9ca0bd2741908bb5ac4abcdf60eb57c995d636088a52e6de248c0d2d79819d8625ed74664f7833e18d601f3ebf94f1469f6660ca5b515ae5bdd305c1b950a99865923e5cd03e5dffee4f1f19}
\pessHexLine{177bf4b63555631ab88c8a5c1adbc1b622af37eb2d344c0806cb8b3c06ae36b5963d970b120bcc7b9156f5614da395bcc26eaf195b1774fded1fb1f1f7218d6646053c5d5678e4d93432b3427c3c73c3fb01e10fdb70f475a9b7b6b3e8df7fa166fefe01a601d96494d83fa051a9640948f2948a5889cb2a9c3cc5b4b5a8e3c44c9cc44596a5154bbd80e130f85bc0790d008b54d1c14f11464aeabd9bafa19e}
\pessHexLine{94b36d30be16a519d676c6239f78b1c949af1e29191780f851b14140b10e33aba00a2769f50632433a0bf509c9ac2b785d31417cce6f5e1e86ade3fa2e41d068ec033eee3b7bdf85440570d39ca31d5136a7d9951f28e614daa9f85a28b96e5d190968c2b1f540879eb8e1d397f2d752157432b5bee5b36a236ac4be52e95afe4254c9c412871efa394e75c262d846676c231f63c634d8f66c722eb2900eac45}
\pessHexLine{9b392ca39974c2f0985d618e28cbec8ae11ec9f751b188409ee04b0ca4cc8cb4c093baa05356d08e4df1695e818a111c587aea6931ee6cc71363c14496c438f90d68bc157fde560c45abc598e361629e23d078a5f56a50694fefad1d66a509d0eb9d8bfff071afbffd0379471e93076e8782693010f6956626e3cb1b41128b925674f280f06e705283deba0f3b90d3c8c0c621ad4cb06918f16a13c3cc0723b5}
\pessHexLine{c97f05c31c17c0ad519327c049ce35fca78d7cc70cfcde0c6adf551d78b6d0ab267182dccc400e8252a5e70299d2c5993638fc411f0ee9888e619eb757a5fc48a7407e8d273a9cb6cf47def3319ebf94713a67373c7f8f3173c29263107b1f72d0e0f9507be1086f4bbc1de9371e3f0efb616839ada445484b3a68064a6336c1c75bb250a13d6342a9c9e1b78755b21d5663ba15a163ea84a1e6bfd79ca84cc5}
\pessHexLine{c1beaac6705b9c80d66a954a2e056a39d6b54c0ca7e23307a12a50ab5469be2425b1567b80b008dc39d76511f4ee30608beac8aca876a07b05cbe6489473b8d920dc782359e17545d7bfff9e46a89b04f6b9a0593889859a3b0778e16300331a30ca6b79664aba89724fc71c5180b64b235ee23fdacc97c8d22611888c6736fab534e9b63eac6bb92e0d9dfa5a42f1a47330eb73ceb71c2778bf87a676a1a91a}
\pessHexLine{79ed63c2d969815236cd3726dfed936312c44825fd2ce440bf9b6bc825626d1f430f45cb023b38608b014cb1b66dd1aa3527074f22f2a56c02cd9a2642ec451845feceabfe6087c13ac7472d527fbda941cc3b382d645cfeeb1fbc72a9e8a9561e12e565ad67e8779bbe3899df851c5bb3a845d6b7468334d355f8ecd844558f2579cf48c7705421e6bd6d89b50a27cfb0bb6fc54eee02714cb72dcb32f9bf17}
\pessHexLine{561ac2a6633b63701664263281cda1669a43e96611a2617ab7eac14bc19d10eb9119797eb05e289afaa1a02f3eef1402bec663f2ca82695b159e1550824adba9d00c108a937dd3e169132e5255410d905c4edcf1411d89860396acb1c752e65c3d8211ef58f15bee72add1ddf3ff5635f8ff570adca3be6dc2847656ba4d8c987a17e5442f59393f00998f7045dfa96673b7ea603b6135026d82d8e48b229b6f}
\pessHexLine{c969d70d21dff2cfbdd8a7cf3dbef97b8cd3f431fda2cc04cf21556b9165ba1240cb24412f3612d02ae9ab11d32ae9effa343aa614d3cc987209e1aea92ac57c8e7570333e5652470ec74a2393464c29ae6b4af034d315c233fa0d60daefa10cf247fc6d02c27c6d882de412c98025e5d35e7ff7b7944131a6ac6652b27fa3ff43c3f9a2a6e4fabbbf7b786974c1947c5927b7aa346ab5e7994938b10b0f789d}
\pessHexLine{f5bb26abd366e67468bfbc986fca076cf752afeb7670da267a405b23b256d25b449ead1a6e16145322e2c0e52384df84b137d2683c544bd7c43771c3d032cd25d60d1a50571af73e4e5dd822e580dafaa0391eeba4ba79449f6c2dd7915b396e751853330a3b786fce06207cb591114ae2b18e70b3e5988c243b3543a4743e3182db95365df1cd5c5c17cad411cad895d137a62405c8b4fc04c146c9399fa7b1}
\pessHexLine{2cdb1a86c4aca02d0830e7facfffb42035226db3a0bc59108f7f94c177a2b0cb98039e771bc849ce2cc824bb5bd2c661b32d8fdd3d25353745dbad7edfebb3b0d3fa0fa0c9a87c877ee336d57b36309c87c907dbfade50aa869ea2dd003778ecee3026fff45161ea5096197966b0c16f8d31ee0611d8a2e73d7d7df93023180a7d7e8eb2c6b8e974d2de36dfd155cfe853d8613ae825ad5a34d317740ff792be}
\pessHexLine{a13b8690ba55a039b7f359a8d73dfd317d029193ac58b25e4f43bcb67c61e24dd363c70f17855add703e5beff613c19404a2b2ecfabad573bc6504c73668d8991dbcd73ccdec5bb559fb83fcca83da06da47c09a168ecc197d835a84b926cfd25c704719b4e56d2ffb5ab826a2d2295a0b41e6add26f24212303c85ce67a3959c9251440aa468acf845a4ad569f98dbc889bf31ea50f206cab9fefa442b6adc7}
\pessHexLine{b27a82e5d8083486fc3c6db2d04b0183615fb4132a5d26b0ff6c88d7509a3c90cf4cc1bb7d4761af8a6ee5b87401419fa0c4fb826fa213dd759906fca4b904b8fde2c12dfa0adbba92939783da77df5d4465e1f5cde124973f728966b854bde7050a6a40b822abe44db46900d8fc88d6b6575c2cf247fea9caf6656819b3cd9cef997441b9c7733cb11dbc198f3e86ee6ff6acbbdbebd0bf3f515ff0edb8fad9}
\pessHexLine{bef7312c13f3bb1f298650b83bbb8a5cf5ae6be9fd163526b51b013baec4cc56841a7e291a8c3568b9fb0dd7bebbe27a0cb6ec5da5ce6e6887393c33b9a8ede9c6033dd778e8d2d018dfb7a7b946e8306ceb0a1438f1b8d963ce1b730536b5f5d6b64e9632ec82e14ae27efb2d0462c1a6e359fa88343c6abb4c0354dd6fef93fe9d7264fe765dcebd62b6ede2ed8f5ffb643ae981cc3f4c5ed6517eaabd376b}
\pessHexLine{98eb03a3c1008374d378634e8341ce2ffecf21fc1fa3ef0aca22479576dec53df5426d409fea233efb09970c237df8b05338acf0a0bf9fb82ffd69cf067eaae0a1685de4057d102e377e34ed8ed05e9ff1398411a1dfcda3a38f961e845e72409f19509bb63111539f251c98fe4a9f6db182499b23ce9b190a17de24e18eb8543888fecaaa5632d31d7022d06ee9bbd4c4fe7efa4bfbbf26c496d10d496bc8d8}
\pessHexLine{42a46571a16629562b7851f02f09e95a3ec9c44c661427451acbaacfe88f2d0dff1741b3558d3661efa58e0ede4d55dac2f962e802c849e16ab2ccd23a4a1795bebaa144575fbebf2b5eec47a535e17f27365df2e2a4b46a11da413df66f213e72800bbdd5fc8bee535e325af5e249fb6f47bc19042f7533fcb9876423f73d9793dd785cb591d86aba235c3b3b68d1ad0f8c8bf447b773d7ec3734360d75b59a}
\pessHexLine{ce5c6677906d0fd73f949e7517535ba17d3b0f363c6d2b346467fb6ddb16466cd288ddb5f8e00e8e546086a646486cd314df66f640c2a8b7fcbf45ff01504b03041400000008000000210065f283246e090000ae1e000029000000757073747265616d2f504553532f44656e7365416c676f726974686d42696e54726163652e6c65616ec559498e1bc915dde729bee185996e560a55cb6acbb026af045b6509}
\pessHexLine{f0422810c1cc6031cc9c9411596475db3bc380b7061abe40dfa1f7ed9be8247eff47e440325983a1760b905419c39f87f7a38a2a6b731dd5ed32372999a2ae1a47efdebc7f9fbcd6a5d52ff29baa316e5dbc36a93355a99abb5795750f9f7faf8a3ad76f763a6df9ded485f75a35e9fa43a3521d45bffba8777565f5358593560bc3287a76f68be897e429e98cd25c596b5295d3b25165bad696549951c6dccf}
\pessHexLine{96a6a4aad68de2abe498b48da20f6b4dd6a91b1c5deabcda924a5dabf2fc8e9a16a7b09b4227d006c10d5916904986c58dbea3acd73e4aabd2baa64d5dd52404caa6a1aa7575eb28575b3256e8d58dbe35556bc1a26eaa5b5061c970d599b215e192e885978f1a9d564d26f72c7fb9b62959cfaa2d9d6ebc764cd38a4533fad4aad2b5051917f48c4c99e91d8451cb9c59574b286a4a6b324d8a0ad56c98dc5a}
\pessHexLine{a71b520de8e85ae1a2866c4bf0c858b83be61005515766a7b3b34165969dffb3e2afafc520fa56e55e115659c1fc6995e906dcd2a68ab66b7892b650ebd9d238767aae0b5dbafe42a357a6ec197b5d4d79438544a34da2b3675154aa42db9a4d34115f2f4d192207fe2e4727b03175fe2d9ce3a30eeed5d910cec3aa04f601b531bf4784f9233227ba558d114f7dbba54bfafcf7effec6317e462f46e187f849}
\pessHexLine{750637b2ad7905c699d38db96523e91de2370f965365554a3658ed0806d7884a182fd32b26024feb3f81aaa51953ba24fea02d7dfec7bfc0f9fb98663b8bd5b7c63a9af9bd38c6c23b7f35eb17e93fff6651e9f2794494835523542f9f8b747f869eac1ccd564828454b7afe5b0e098ec099a2cffffc9e96a0bbb3e1b213fd71f941732541899e03ab21bc9373109b09a5e47c1ed62ee82b4f3cb988a30806aa}
\pessHexLine{1a5d88883a5bb8eaf7c80ab09f547ab62eb1b8b3c91f1083358c00f260f024f5e2e49c9e338d8e5522de9cfdf8831cfaf18798955ede8174b3a58fbcb9f0c5e31a4b6b75ab695df311962d297473a3393017a86805c8decfbfa7807a0112eb3a2959938559ad92a26eb03ef050a85a1d1bfed81aab173d3fafb9f750c7b10f9d13ac69102e059725ad97299f45865be4bfa2d672ece67a81aa5742956ab5f074}
\pessHexLine{16fa13d65acdb7e2c9f5657ac8629a70e59007d80e91e675d59f588d99a8dab965e1dd223618392766dbc562acd9017931d960e215ec81281a5c74bf6be29ef37e78f4d140486a473bf989d9525522c13f863028fad0bd0e675100d8c1bc05f786705aafae4939d638eacfe84f89bd2b8a2117c64521c4de936ac38934d9ab354cae4b86b0e1eb64d839d67fa4f398d2fcf10522e832f7263c487828b22ee7fb}
\pessHexLine{b25c9fb08935dfe8a755cbfb2c9064caa944688ae7735ddeb8f54fa077a784c83f170b2c3cb3538aa23d6fbe98a21712eae717f46bc90bcf39c9ab1baec8e731968f95f7a9d4744d44045a0824794c1ff1b7dd93ba88d71932ff6fb57ddf6163134bde71ddcc4e789413b7cc1947819feff71fd600423803a00534863ac34896ca1635451a7a5aa1fc34c6025500aead01aedc5ab188804ec07e671cd8a8a5b7}
\pessHexLine{c0882aef9b3ea3492cbdf4663ce1dda5071e71e89f530d3f96f2485dfbf7beff632d20279c614cd0ef332e30609f0018d26f6046488c9379556dda5ac2c4b312911a544480ca6c28ea8ecdcef79126cedf05b0d1a47300495b15b8d8ccc9412c59e1bd21acc73a2f3cb4b45f5cf73dc332ed65d088450e9b3d25de9f6555a1801ab7dc90baa37b89ff714c737e48644e9ec075808732b30470eec98de7893910}
\pessHexLine{7f9ab7990044d5f06c2393046291386ab2bf002c970e77f2dc581e40386260470eb3d6d3e3f8512b8c159cf80c981fb6e1648bb8eab6bde584d2c9d089074cd9c3c213c514c70ae5d2758078bd2ab4e5a422faab8f14413708a7ba6db4f0ee576339248185fd42d57e5be61af9914351eece4ebb3b4e8c7d0f8a315d79541242b8e27b95c4f5e9eb003221f9358f68c0373c17c9b8d78f95286d760fe4577946}
\pessHexLine{20665606075557e27ec563946d73193cc59b5d3e8c7df8847c7844bbf709fb92ab144fdcfb7ede0b1daf3363d6d1acffb2cd6e008afdd8aaf257aaa69e564ccf833585ce0830ec25d2183d8ce40869352ebf6371e663a2d7012f4d41211f6b400b0320e71231e1ced9bdc866d0e6c1d2f010a1012322ca18263623103859fabc800b3928c050544e15779875cad0f57e9653991592a673515de777537df783aa}
\pessHexLine{75827864f00e24af77b54e5db8644ad754b40a5f234f4d8feb09f23310b83e4aee9f440e2e183dc73e4dfd2b8d7f9d425ec2da77fc0576e636bc2b7d8daeecab0839936e109a68edc6d9f0d0343cd550d6845c459540b2338537b75c97b768f05ad41c1eb866fd53960d992607c203904f299af5c42d2adace146df1ce3f01f55732d40e793978cdb886cbd09b4fdd9b437866a26a25ef35673914ccfd338e4d}
\pessHexLine{b0bfff7c84e867b54cc9a843300b239f421e4e101fa337a31a90058d88df8b0648c38f41fcaa064951b74c2df50da6122150c6dce8f542cc92f89dcb60245fb5be132b24839d4aaebca55fdd378ea15aaa39e352d321d1592d3f45c246bcfb4ab8ccbca7430d148eb137a2f424d9e5a01c8b1627b62d3ca5bedec8bbd4d386aaab0194f8f8b924e4221acc9e34139d72a2511e74c9f3937d72c1a6f938b26378}
\pessHexLine{39b9deeb921307e68766f6420bf4eb5e6486c16798024252bd91140aa931c63021d510bc77b67bf2e427ae9ab1d18d6ab25c5bcb91ca3168db34c5e774e3131774b3c4177284d48b71b81c383cb48eab608d98678750631e37177de5e3f4aa8fd3a30b17f1c1f0e40e63a09f70c643923d3a2503e9c1297927099e34f6ad3bd54e45db130de570fa7da0918cc80f869d87d72f547f0645a3cfd2e4e10b4937de}
\pessHexLine{e44fd91c65265a7e962dbed14d358705fcc3c930819de827ff1f81ae03b78381f0858c7c48efe1ad5faa68d396363cf6a20c6761b3a1a55e21eac77d4672ef59e8447bbf6de8aa6a207c7f895a72ced186ae8616224fadb54c4b279a2dff13c0dec9dd6ea202f998361ddd47553c2f388728ccd10fed5e5296acaf7afe60727e14717b952c9cba18210bcb67268ed0e5254da4ba4d52fe2d47d927fce8bd7964}
\pessHexLine{e4078ad0cf6ceaa39ab6171f1e4776028a50c7b56d834a659dae3db687727c1e158cff4ad9dbec95bbcd7199db9c2c6f4df0b7af6a7bce1e97a6b1d0a3c2c4f57d361d2df1447cfccc25602f0ec36e78cf17f8c16600d8747a61015047ba10abeaa7e3e18e3486c976381dbb6156e161a11c5eb3f84fba56e58d3e6d48f995cbfd5df1889dc40f2d8ecba08680f7fdb2efbf504b030414000000080000002100}
\pessHexLine{41a23e35430700002e17000025000000757073747265616d2f504553532f44656e7365416c676f726974686d436f73742e6c65616ed5584b6fdb4610bef3574cd18be8d88aa5c8899d47d1264d91835dd8a1001d828458912b89115fe12e23bbe7a2407b2cd2632f457e4f7e447e496766970f49541c234181dab02c72e7f9cdececcc265958c6d2c9cb691c051025795668387fea79fd1f65aae40ff13c2b22}
\pessHexLine{bd481e47e9f9e24a458188af273e178548a49685eaa23d2fa2443e136af12453ba8be04956a63a4ae7bcee7cff425ee699922fc1922a19e8284b1de7f6c137ceb7709ec55769964422862932860ab214f442820874892f4332ed601ae1cb42045239ce1817f3ca44904a4789d05201912c2205b32846ee3c8faf602a67592121c8d23022a568158917e995a3ca00a5a95919c3029dd90725923c96fb901568a2}
\pessHexLine{2882451f48532c671a5414a282801c63dba254e9a24c64aa65e8e44516c8b02c9042a421ad4745657d84260ad20c3a0a96522b167a0502ad5a6545783b944116a21b89088acc610dea01089846fa20888aa08c34147216a592b441522afa8875c4ee5db13501028db0cdf0018136a254df39b8ed3829a2a472c4ad2bce2640592ed36b5266c7f29802b293bfc9a2aed5b3e85223641b29751aa145bb047a1ca0}
\pessHexLine{a79732284d02a1ef18dd04e632259465e8c7d9dcc7e0f73c380519c7701f3efefa970bbd85875f0fe12178fc90672b7cf6e0e3efef6108af88d485fb0ee04f6f087b3615bce8171415a3494f318353821f05efc1a9ebba7dd434845bc86d64ecc12a0af582959ec2fd47181a1457ace04523cb47b5b2f0f52a7b896b0bf156c242be4143889dcce815229dcb4659a76a543a3874e1115b0b37e31bb8b569d6b8}
\pessHexLine{0522f1d9dcb5d29b188a9f94a75922e7621f10029f76de4b6302ee470b1322b10f3f0bcdc01246845683d36b323ca734f1a5554481aee28cf1e5a8d6f48ae815811e4b5fc978d66d2459e7225399ceb238dc4082238a8b6c7a936d4acbfc7119ce255bd05b4120729834a946a9b5e2b498d063808f44412f8e5129bf24f2e161456432af910bab9ae3ee885830c6c33a72c6c1c48add3319bb424f8e5c66e959}
\pessHexLine{2d76656256981be65809e745e370a313dfa571940ada698daf5876adab7953a6d1e5255ca060af767accdffe76cd16da70cfecbe013f7a9b08598e25be5a1a8f8f8eeedc45bbbdcaf18a8480eca80acfe56b73a0f48beadb13c465d902dc0aa072c0902c3bb66f4d75415417d61fb34c311823f5888c1f7325a1f7e3ba66d4308181a6c53cb87befdebde1803cea4daa8557402231076fb190b5c09acc5dcbb1}
\pessHexLine{15f80805c286182c2635e56450c33ab1f135a95a130c6d719958a23a8d5ab1ae88f3264616f991a55578b80b28151d9eb443f1f8a15d9594bcef7af40a370cbda2ba3a225327bcabac4322e1e0eead6778ef06b164286ded190d4e46770e47ad0c19b58a1a1e568125f4cd6ed8ce2782bed9578cffa65b4b34bb16f308ff0c12b65e59bfa8e1417c39b41b79352025260507f70eef9cac59f0497b8736536a43}
\pessHexLine{b7cd6f6fe50775c83f696b100ba5be3c0a54cb6f5507cf357e1f1d9f1c0f47836dbf9bdcc3560c9b98179421fb064ffc9737457f851caddc6de36609866b045dc95d47eb4d493dd77d4bd825732d1a06ccc17af5ad406d07cc2cb7c8d673c92fa2f94223ede63e1936fb6467f000e4253692e4681fbbdf54557eb4202aa85e4dda25a78d35f3fb4916fa8150246854b37acc3968737a3bb8bc9a2966a6de5619}
\pessHexLine{b50741bb6a3226ddf2e25a1e7a93ea46e44595435b1adc6d1516b993aeda4ae57a706c936f7d713389b8c1b72703ebaf3471f9181d5b6927958c76c2e4a55ab04ff6b923f1703a0889a75d5e582561d943707038c2d9e46da4afc88ac33686bb70ae92e61af6c676b7bd69f4ba397e36f3d32c4de5dce62a27d562dcde3cabeb58bc6b7de1ac3476d4a881d016a08f7ffcc34bdbe712972e9375ff51f5dacee5}
\pessHexLine{f55ab62b9d36b39c2d6f7aadba49b01d2fd50322f4451836354fe9babfe879959e4e9d2db06b6edde2deda11368426701be1724dc05b2da0c2de23cb79744dc4e5339c88f5540a9c3307c343fac1191827f8039e91838c661c2d11021ace243b6be6751aaecd381fbe95858e142eca4b9abc0f14c68dd44bc0213de903ceabdb13ddd48e993e5f0e3493dd197c78871930b5d1b2cddbda98776a1f4eb9053dab}
\pessHexLine{27beb39d33a09582920de78777ebed6a6bc6a305523ead05ac2cfb5252f23f17e992b87efb13ed7b6f97b4c86577173bc6953e7d543bfb5334d033d29bb3e3061ba177fd70dbd497cfa0b59ef1ed06faf61306de58e3f1258a49f9beb90411b1b1c0ac7040cf3856699950bcb3020342a09fb9756fcd59c4574adc67733200613c050cc06758b886e89719051c40e36bc749d4eef5d7ae03b6bafede59f5f2b6}
\pessHexLine{31f4b914715fbdc18e12356d8e045cb037370297e4957b7328be36108d995ca5ff47f15a9bdb3edfb2af64db563bb1797e10b2e61a13a135fd9f5375849d83b9dffaa5f26e0f1e4e453b28b87c55b23289d05459e3bbdabc523935b72aee2679bba0745dc36c31d87bb91d74682a0e33743c905f24b3cc7359107454e599fa0ca82c9b2174000f1f7cc73db2bb798c398e44cc77dd75fe0b504b030414000000}
\pessHexLine{080000002100aa73550f3a0500003410000027000000757073747265616d2f504553532f44656e7365416c676f726974686d4379636c69632e6c65616ec5574d6f1b4518beefaf7811973572b6d4dc0241a469ab5694b4927b6a1459e3ddb177e8eecc6667c6b185b871807b1127240e485cf81570ef8fe82fe1998fb51d679bb88896444abc3beffbccfbf1cc33af6b55d88a278d9d5622275137aa35f4ecc1}
\pessHexLine{789c9d282b8d90f393558ea59b2cee09336e2a61fa6c8eabb96a8529eb1385b75a18a164927c75c69778e2e7145d34cfc3ca9d838f928fe9383796555470a93969552d784b33d552ee63a1a93007ac2800b6e034554bae93e47929347159344a4843b992dab436379a4ce96cac2c784158e27360b5bc69b9e6d230073124d63470d5248c4e1019f610862e0e6a5b19d1549c0a31176608f7857ac903648e7c2a}
\pessHexLine{6ef81a3304dbb42ae7856df93061b2708fdf721705470a2bec6b6c2b11c8a530926b20290f8612cd8544c6d2d6bc15b9cbdd6de992cb92c7f057b25a91b679eebc107c2d3402419a396fa5c760a1664236d6105f7a4317825bd3b64152bc48ba604d89fc4b5515191d5715cd2dac8187f898906425800bdf2b2076b12e5825f072952507779244b29aeb86e53cf4f9becb7ed3ecc09944a1ac57b972dfa5a5af}
\pessHexLine{be7b80ed0afcdf61955af6f807e4be3d9fb0cb68cada7675a25abee5de4fc3056b059ba2bfdf5dd021bdf9e1e7efe9ec94bfe0ada28bf32461d369cb17f4b46b4e5a84e00fe989d086d2f0f759e58a7031180ce8f0881035a55b29649e7a3ab4530f92a4e033aadda163edd77c753b66bac4da3a840883572fbe510521eca3843ad638bc08971ae59196d851d520d2262f30240127509f9a1a778ae4fc1117f3}
\pessHexLine{d24c50983d72a44fe98bab8edda6487fba423856cec0ac1d9b4acccc139c824ac322b4600132255762e1c5646a8b393793caec519a71e8da00884469e91ec708ee2158be6a7896b3b6a074b77648c1db8fe8931eeb5d613b8e32933d76e7ca7192fc4fcaecbc8680f0e259abe62dabd795ef2b4d2487af4e7b49676b67d4bc01151c1d3b80c90e846f4b8439877fc9207ae523e43aa2373ffd7e432b6e6bc4e7}
\pessHexLine{a46a3e678e40152ae4ce8713e0033a5eabdb90d67218b537c85caeaa4a681735eb4e56469005094182ab35fe5839ae47f5dea799af5f5defe75d9fe378e01e4fdfa9bf1b89b82764e6d4217ddaf842efbad0dfbf500f8a3b598dd56588a6f7c6cb7c35c63ec57f490c4a3d1107ebf50741baa3d7eb57830e180df5fd8aa657ce4ab41e13aa3488f59b5949cb151d7d09fb700ddd1cca0dbc034e76771803f92f}
\pessHexLine{c04608727df2034526f1769bf08bff812dddd59a46beae0b8a6dca50563a8a0558dbeecb89f7c88a77e2859305c7e8aed4d09a4938f1cf3124ccc412934938bebcd88c08215f8e4b0c9340e9da3f6553814c57c420279ca137e6d20d32a22db49781fece7ec8b6466f8fe62e2c540c8f41bc0e6f710ebba1fe5d99d3f2219c80e5168c32ac8aed48b76ef21d42a1812e8f5f0774873ef38efb506cfb92b8762c}
\pessHexLine{36eadff84e06664cd090300d6e036eb1c21521665e3e0404865dcc92b772779b24f1b76cb2517637fcc3076069ccfa2c0ca7675b8519c60174e82aadb9f1859e582916e764b51bf522c628d0ef9483592809a3cb566175c33da9dcdb1913152f36d4d3063751cc9b7226dde7c28245ceb4c2bb38b3f693b1f15f4f3e3819a1c5d726b9beab27ee356505ecfffa3375da8b3d7ff3ba496f7efc83aeb1ceeb331d}
\pessHexLine{f52f8c369c7c3bf3b2cb204030a939bca07638373b139dee442d50284a4928a79392f5b56317eedab18b18383ef8c0a366bd75c67ae906e277554abfcbd1fb821e0d6ecdaaa7ea21a6fe850e719f03b82e6df8bd1a4be9a28997f1643390ed314686f87cfca53bcf5d4c60a8a35d92e0cbf00d5febfe01504b03041400000008000000210019633b81de0300001d0a00002f000000757073747265616d2f5045}
\pessHexLine{53532f44656e7365416c676f726974686d44696374696f6e617279436f73742e6c65616ea556cd6edc3610beeb29a6c8a152a255bab91470eaa06ee39e0a38a80b740d63b1e04ab32bd614299094bd4ada5b50a0d702458fb9e4d03c41eec99bec937448cada8d2ca775ba07adc4e1fc7d33f391952a1a8151dd2c05cf8157b5d2169e1d9f9e66a7f4f6ad32764cf614a5c123b1569adbb2fa81c98b13cd72b2}
\pessHexLine{137d7d8e9b5a199c43a76630b75cc9287a38f90ceec1f106f3c662012bbec16252702f65ba855a63ad558ec670b9869c3c1b983c8c22c92a3435cb71ccf5d35edf871aa91ae52e7c2c76f24152d125d39c2d05c28b191cc08f6d8df77f8da20257c08a9fc99bb43f9103b717e20b6c69cf0cb6bffd01db97af13faf89e9320ac9cd4ce05c43378ff17cc12f7dcbefc3302f805cee770f80462a924a6f04512d6}
\pessHexLine{16238b1b383880d63d3686a4b4e67e7c05cef5060efd7f0bb6a4f462a32a847893429ba4304dbacd280c76af00022d683838bc998c3314779e927e7facb3690a3a7b040f9cc5881c298d55afbe508dad9b3128620af81a0e02c65b8c47bd92bf6c0abb90ba4517e5b2253d2e8bc657cb2d5e91a6474672e1e0d22be13f73250d01423b78b9032a6706cd9e9afb0d54c3925727241dc8e47511144bcae043a0bf}
\pessHexLine{7afc040c753c9c0f5349fbf8530a2185723e82d695d217ff1bab47b0fdfd35bd6502e5da96ff0da7f1a0e79f8addede66ee2d93713043525453b869fcbbfcb69e1f4e7fb8ab5e076c157c657a0d8d9e90b12acdeb001ccbaacdc369a8e35737c3381a3dc364c40857a8d6068f677d5039333499fb220930815b3488420f873e226a6356b33c73e8e0f1c31318d1fa183415de159d02860d69101d52e0a43e9db}
\pessHexLine{dd45b233b76aa8920422c15d60ce0b0c1e36befcbe1d9384ead31960b74eb5c9a6b427debefa9bde32ab8e5c16946136ddbe7a9392d80d37f34fb721a0b737eb5d9e771cf5213afb93dec986831e9a6aa0985eef4e3d3c58a443f20982ee631e0a7c7c8944edce7eae2ad2e686c622578da4c38399aeb2b956400783666e681e032799bd52bd5663bdc0442ed4bc64d42b0505eac896864308d49f1bd7e8b946}
\pessHexLine{8bae44aa400d1a575c6245e1f9461982781706b80dc240005fc27da7d6d52b136a1d489a966f7243c92e11cabec97c188b25e151dca5cf82950f3a2d24e40f8f4feadec437a7be82731f5708db4f6dc948b037e9c3c6988fe8d192149c8e754759be11c2c8b99b03034df791496822100eea96a3280ce086e55684c21ab49325315f41944361af78ee9b60b4968655b5e8e7e2c5597f5f703c2491e913ed3ae2}
\pessHexLine{6c7e5df0b3bd8207655afc8ed3c5c5c2d947cbde6dcf5cf410bf7beb517cf73649c2408ddc80bee132eb2c9d06579e0b3aaf8e760673bd8045142135c4bf5fa7fe01504b0304140000000800000021003483af39490a00003321000027000000757073747265616d2f504553532f44656e7365416c676f726974686d4469726563742e6c65616ee5594b8fdcc611bef35754900ba9cc7225d98760e30d226957}
\pessHexLine{8120c95676745860b1217ac89e615b7c2d9b9c9d8963c0080241bec5418c9c02e760200990532eb92bf7fc88f925a9aa6e3e6696333bb20cf81009d8e1a3bbdefdd5d7cd348fea443a4e514f1215824a8bbcace0c5e978ecffaa165955a78ff2b41061f5200ca5d643e34e64a6e583649697aa8ad367e2faf6418fd54496da717e71211745aee525d8295a8695ca33c7393cf891f36378194b40ddb5482015d9}
\pessHexLine{f2a010aad430294516c6904fa1c2f7114986304f12a5712a14651ecaa82ed1a9d3b92c979097912c6504d33a497ae362a1412e507a82433292c07e02e938d05294a8026d53648fef9025f661ada566cd7221c3ba129344422968189a198a02a679c9ef6735460c1527f9b52c6192d759e49cc8a4126fff7538f6e149a521afaba2ae4069286598cfd9ce2a2ef37a16b388a95ae093487154043a23b208c25886}
\pessHexLine{af64e458eb7d7880c6d7598523b33ac5c85268a6a5d4314a2d64c52e68582a99441a8766bac2cc82ae39a5be7370e8389948a546ffe550ba4e145a57394e5ec80c74883f113c54b34f0a897ee798487ec1731e2a7bd12f0818ca3ed8c23ae99c1b73804f39ac5c05b61c7028baf78292efcc45a938e49f9dc311bc5c16f2cee770f15865155ec2f9255c9cc8504534e4f40aefa9940e8055425a27952ab0ce30}
\pessHexLine{22529ba0b53520b03a6ca98c30e2ba52195683bcc2e23b7825975c17da070c1626262f65da8c66bb82509411b834f008ce61f5fa8fb0fafdb71e1c3980ff4e1714e917653e5589f4fbf3c02dcc53a0a9e88696955f676aeec1314f05b0bef9ace1b38551f09f3fe39fc343582cfd7bb0faf2af74711f566ffec672f8e9717379ff73383a86c912e58589d05a8522c1eb449a62d728d02806d708f6687ccf161f}
\pessHexLine{0dac307eeeb4ce50201cff7c3fbd1e6a89c55c429ce2b2380277f5faab46e3b8a7cef39f8b42bfccfb0a1a711eb87d4b542a661c2baff509000354e6342f5e98079cd3c68354a6014ff3d3a284d5377f27b1a3fe5b920cc108ca69b2fae61fadd15370e768a9c9a3cdffcd48f4fcee25cddd1abe760e4ff0fc7c3a3d5162d673472e2ab08e68c45044272ccf0bd6bf66b6117bc3931154652d03448ab55756cf}
\pessHexLine{25cb1552e745eb68d8cb37555920af025da75cd3a80597ceb5d2268b8eb12928afe1229eb60aac709e7109a24299389206f5ab17854ee8866c0863916126038c82892c0db073e29046d4d9344fa21d6ba793e2aede7c050a93f4542ef5e64a1ad985bef118943f47c0be03eeaed70770cfc3ac42d0b94323383ab90c3435b86d05caf99e53be8735ccb72b9f1bc51406511449fbd2e8cd6625d5aad354fe1ce2}
\pessHexLine{b94d0c5cb0c0117c2c30ed7542210f1239ad0282b4524d101025f6901ea2ae41ea333883a73d607d1045bfc47654c0d30d647d4ab6ade1eec7d845d3a25a0e807037f0ac3ff06c63e0d965678b7b422081605d81b5caa3604592b2dce1ab1bdb678feb8c7b85ff24fb94bac69c3a7a2409825cf2ff49868d9680e719c6019e999969812048b3576fbe806404095ebc816eb8e738919c7276dc05e1ae67f080d6}
\pessHexLine{0beb754fa84a6a090bcf349a53461ee40d15f31004db6c46ed58ece617d45648936501941870eb06e9cf48ed2705b7c21e44a36ba9a8c2b8990527c6a89ebbad7d3521698d507d8d1d1827fe1632223d589bf4cb0f749e4a604853531acff0be6cb1dd0aaf5b84b70f9644543233dbad0959b1f4658278c192db6ed9732d409b54b4eea0db6b6c1e63941be3837e406eba57a329ac78b16c5aed7063b2537bfd}
\pessHexLine{a97b72bf855e8b387d9d0465b4b4b810edcddb7f1389aa4a61799979c4430235d53c8ce36c9625bf35402b499549a44f76fb2afb944536582f2cd8af5eff01475f22d7a4fa41310eb291a48e08ac73f3d7d6aeca06235c2048629fafa40d65984891510bc61785209a79239a9edf91e3634e5e135306b29a2ac3bd251f9eaff4181df32cac3f17e5ab215d6dc85132b5bb9ab05c10b18ecb2eebdfada00d0cf6}
\pessHexLine{0c1df54c19a182cbf57267174d7e966457e323e672da58106fdad125c086f6a6614b0f0907aa63f9936560fd43f7cc1a5ac2473fdbc3da11952b5e60a1e2dfcbbd2a2162c21ea42c24e08ef07dd48191c7ade3bbd584adf47de8b0db2d526f9d1737a543ed78b0e4f74e5a8f876ce56bece2ce52261022c6855c8e297a471668156fe33ff4de7a1eb4f136a9dadbfed1cd2dc81a63e8143367701a627c7a55a3}
\pessHexLine{97d618be3953b3b8eab3dac9b2cf3d4d0592393e52435c1797b6ddf1b6b8467d0a4383f584bbc88af67611fda40a1724569bcc2aac4794d3db3067a2aa4be457b611e2b6b9ed81a6781fe18ec11dc37fffc41df76bd378bf365dcfec131fd6d10c33d66cbd79c2da5ee91cf9d5da036a3328f0d770df8371e7c09539e880ae80d000890cc26cf345524a11613c90ebd131026fc98d174253631705fa82cf78fd}
\pessHexLine{b76e348fcffa2ddd4c4362c3b2baadafffa2598ec44cf66efceed0198d7f55d3b1872da2cab2a90d74f2ecfd0f460706c21394728a25a32dda0c05d02ad9855e68ce6e4042fc20f2eca03db49e6c417695f7a0aa889eb619d933696bb5ca0ed0c987bb91bd367d05bf35e5cf971d9eee70dc98d2416ab3dbecad99737210cbc43da30bac2032ccf3ba469e9392dc9f28dc06dcaa0b27de16a8cd65bac36d3a72}
\pessHexLine{b0d13c86ed39c491c3a9588b026975365a9e9d101026f1d6ac6fda10c59c88089fbdfd27bd7c67e2e8b504693d20376b8e73e05f4b03b32d653d86bb6d3b33a88d85119861c16f6499b75bbc1ce2bce548f916d243c433ef162f5793417cf6d3bd49c187ba199da3e4de4e9e41c8f95c64cbe670b639626d1b998619edc004612b2e1adcf098c3c67617d460ae59006bc76a9b993407cfef455ffa6560258df1}
\pessHexLine{f62e7c0463da09f24bbac32cd9f774de4c8aecbcbf78d436e01033b9faf2dbef83c7b4b573af5170081f92f0e66076cfaa5ae3436b3346c3ab68d49d3537d1bdec1dd431cb41c76da7ecb75fb6b11f80f72584dd995767fc1a6b7d272ad76ca1eca68932d81d7151ff3f5aa7036ed36329e8b73007632a2b686526a29c515fb0812229b713903b18c0ce6d6b1cbb8a317fef789a24750982fdfcb2a3192b8234}
\pessHexLine{8f68af52ad99135029bfbb459e8fdbe44c9bf8f73ce67d56a4e62896e8e4ea775f803b596e1ac08bd4bddbb8458b95f754ae2dd3563859e839032ec42de71de48c81819f66194060ff9b72218bcc09cd5c5588d6688ecdb9d5bfbd358ef384f6affb774604918998a884be3b848fe874214ffc5256e59227ed87043f7d87cda1b1f0ff005eef77d0f5c110bcda54dd86aea63d6f4f53505de74115ab32d22d40}
\pessHexLine{30d71c6c67fb9f2b7068a9f2e8c7421a81a515341a3649b4ead280b880399327cbb2bc4c83ac4e898d2964b14424b695c60fc1a176a7631f0ab5234758d65a96b8b16b9c7b07f676fbd7afdd7e9a53420346c3647558717f1e85bad9b72acd1f9bf9b3321236fab44b1f9e257ff3b6b045dfa8b9dcf853f4885e66704dfb33550153008c116e25915312a2e9011e867b8a60c2a8b951086bab7a3d87dbf72137}
\pessHexLine{3bd487d892cea4487c7d45b5e6ded6414d03dde024eb5cc5839fa0d89d270501861cabcca0fd06ce9b0f24db3f83ff0f504b0304140000000800000021004bfcb15eda0d0000cc32000029000000757073747265616d2f504553532f44656e7365416c676f726974686d44697374696e63742e6c65616ecd5b4b6f1cc711becfafe82007cdc8cba548f9448946fca09083630b94811c84cd7076b697d3d97971}
\pessHexLine{1ecba51d0346e018724e49801c0de71020c9d1a7dcf303fc23f697a4aaba7bba7b7666494ab613c922777bbaababaabf7af6382b166dcabdb29da72266222b8baa61cfcf5ebc987ec0f39abf9b5e16956892ec9cff96c78d2872cffbc54bbe298b9acf985a55eb2787073ff37ecede8fca922fd842d48dc8e3e6a08af215aba3ac4c457ee9792fda38e675bd6c5356b44dd936ec9a8bcba4a919cfdb8c5751c3}
\pessHexLine{5914376d94b2326a929acd6f58937051b1a5c86150005b55031b20dda977b6e6d50dcd6475c34b266a7611130792e58b09ae666555ac610d901040bfe6572dcf63ce8a255b56bc4e589b8b6551655e192d168a365b54d1753d659f242df016c5096b60b816282b6e13e58c6f78dc122f5a3db851cc176dc5a7de27b0afe4791989148658d414198b8b3485c9b5122f9a17244ed400c51b1262ea1d1c7a5e1e65}
\pessHexLine{bc2e23e072e03c3e50daf5bca2e439abe30275fe9eb8fcb8441516552d1f98a5ef89fc9683cd8b3c2e323891689e7273aaeba81234f2d9f7dfb113f6c94dc91f7ece5e3e1379031fd9f7dfcdd8cb0f782c1638e9ec4a0e7c54e43c2b9b1bfc86c03860cfab621ecd452a6010d45e1b18483df07c01f880e3a5f3aa4ba0b8142053cd4131cb8657ec627501df52c9171c0c2869c197125afcd70422e62f8a2c02}
\pessHexLine{1a27ec1902a581fd03e603206064fbe55f03f98b6dbffa8b9940dfb65f7ee331f63bf66882b064a7ef30b1949fd8f6d51f90a79c1d319ed69c3da2892bf6163bea266f5ffd996de0e72b1c98c004fce370a618435656cc8759533828a0b609d84335dfb781cb7c3aade795c8f82fa33a992a887e185d4ba124701559876080bb04d36ba592bac870d493da0225a7fc455badc51a90e99fb3b9e2c952d037ece4}
\pessHexLine{14783a6207cca71ffe1c7eba530276c8ce03f61b5c2d49e3393e03d32d2a437647eb9d9e516b474693f8d5979f14f9873641c3e64310c895c13c3b640ea35ae41d61efc555bdbbcf4336c682e701528a8a67cee187605a39bfdc83ce4eb77890eef31342c723b6fdfaef7b1045cb4ec159c26c912f5ae98d56ec92e7008b547c8ac68593aec1ea49c04f7955907ce0f55991a737eca54d7ef6048c10ac3514cb}
\pessHexLine{9a3d7df20ecb017c21b8685a8ce60bd4450214883f402e50906c4feb365322d333f014b0d58685f48d6fe04859d6a69d56804a089203b21566f59310c6a5f7405f2a17f61c878a1e6cc1c1dd2d6a2948219d888a2f71542dd00d83e721a7317842e0b797029cdc1b1cd1fec3395546aedccaf68f5fe939db57ffc0a129f209ee66259d8d6d4dcad7ca19b8a15c29bfcb2da4677a3d081067f39b3006f751b304}
\pessHexLine{64eb1c1f3dfacfbf41ebf3bac1e127122f0e542616b333bd2289d69c25b1242639dd7efd37cd225189588b76c412ed2f072827f05f3c1bc69c6179ad78dea7d5b7c8b089b7ea9abd843c20e45761ca970dac9f2916da7c59a40be728d513290f8260c59e3a072005a2e7f05199003e01e221cd48d6d3a3270cdcf0656453a3a40240f5ea8bddd8f13af1e3a788221d8ef1cf3d31dae3b31f8aee40e150dba71c}
\pessHexLine{b45c7d877c6565cae5249b6e481e2000594152c969630668f8eafce86988b0071b473f34a5ec8f8eb2475282c0559e819d440722ce4686245f2cc30c1c51b29920dde3998b1126710a16606375fbed3f518889dc77fbedbf2632850de5b187d70e5c5ca090f43eb043db04b39e204b90621c0fa02a9005b7071510cf4aa0bc687ec5332912aa0a78ea085bc125594a419aaae58afb492f8e6a86e2288d3b1221}
\pessHexLine{79223bbdfa3fc69d0e6f56208c8bfcb262d532257b77c40a77565bfa7249d420765e63d40420c02f89985dcfab0cb32540d48d355661f9b5eb002b828bf1803b811ce6609cf0460ccb38e172dcb0d0190fdb87a2023c19421b342779dc727d27054ce39b6594d6852598e438595b43a4b0aa45b558a3b05ab20fb36f1c4c98bd6f00e5f0fc946d9c0918022962bd8419331db7368bfe2479fa490916a23d49a6}
\pessHexLine{6d639a9515d9cf0ddafb0d9849e03267bb133790f4dc85b3ab5c05153930fe08425317f47a346086e600f7dfd8666ad189711d0870ec3c74fd924290f238755b52db20a4bf1b723032949333c1bd16b36042291f2269e639542c07a7b0584e28334198cfac84da31db705eb498ef7d86a937d9e2e7cc4fce950ea030f1131c9f53da7cde4fe19c9c7aac9a40d08e3f8495479df94add2d04e621fe235dc1e09c}
\pessHexLine{d1d249dac4f85387fe2ea2417970a0a2116b486bf588b4041ff8c0d4034a703a0bc26498150bf2082c390f02048267f92bf3d4ff2842b39f03019075d585bd7927e51c2df844296f6f75a8625f0ac937f61ac076803308731da9b2a373a73213e995c5b5ae0e2427a1a1565ca3faef4449ab97948034a5beb6bfff4291f577193f9aa1bdea0cd10186e71c10954b7ab105e01f1eba23a0bd0dae7675b0530fea}
\pessHexLine{3a0f32712b2c0fa4df2aa142aac3b6093225ba2e1ec1f04e3128124c2eeae9913bc3c7297046f00ba71ce314fa714427a5790e145ec199b8e3e614e2a4286a22140e352c4c95a7727dd4dc5cabdd9f4fe57a356fbc4d713a740a77d2bf749d86e884dde91c560f0cbbcaf08cd3b66384f14f4f59cf4c6855df21d409d8152253ceedb2478bb0d2c989a51fd9cb098c96f480a91f069579078ed043a953445dc8}
\pessHexLine{a881273e5738c3a832a63f27b9c41cccbf9de7f15e94379e568e77a57449a0f3b11d3ec6d4f123f101da522738bb959fa1ed833dfdb05e82bb143c85840110eeed64c12a194024cf46da68908edea9416399ae95b677468cd544af8733d9dfbd31b0adef533668e151e010c51b6a39a1d2f1d9f6ab3fd969373c6a78656225f2a919c62a7e3d9533a0846ff3be38e8476ee987189114df10057905cbdfc709f6}
\pessHexLine{c1f10d757e3c5d9f287e91a39977af92c54d47cd764846faf961ef1caabfc94a7603df95f74332ff3477022c8dae27ace20d8883f97994a6ddf58aba6ca9d905041a7ed1dd1ee86b2a6c88bc11b41851f8b824467c432060d709af3848a82af302559b454d9cc047e5fdd1af235fd47e061bbd0fcad472eacfa8db88bd58ee38d121b7b0d34caa8206f9d2edd7b95a47c584df4f6a6c7eb1e4e8ca20dd1043e8}
\pessHexLine{2a9e02e53f54ade1caa0b61be8a28f0b84fec1c8a27a2ec40e42b2a0b399ecba148760b2925e90dc73d77bc644025ba80837d38006bce14d20b10af857bd35dd7ebe585d1cc806523dde77b608df0e3fe9bec620f8c3f4a5bba2bbef10b02b6dfa3af7eb9e586326a8f45ad6a6616c6728832b6f4b0b1077c9ca2e334ec7f2be3bb04f94f6796fd53d93144feedb9d7aadc872b84731d67d8c0f9e17ab41b15c}
\pessHexLine{826aa7397f604abfbcab50867c38762dfa2e9abcfe52359bbc683eaff8da3287b335cf215f3c730211deae3daf8a12e1090f86fce3094d90c558cf2f1aeff32c02b4787d277146f6df59a90e08744e152b2b5ef36a0d0e8dd35b021c197c50e31d7d7715dd96ac299868eacebfa95390723a86ab63454884c22caaeb378919d29ac7d4a572153b3ef5fc141c2571d03f81b3d7cc564c16e90fbc28f042bdc131}
\pessHexLine{95dab5f8b179d1b9883e9b296c6e7aa4710a93444cf5328209d76072004e78c2765d752fbbe8c929bb46d80ce4aa5f142d08a67112e597bc4bf326e8da881979b1b6df1d4aa714605a3a9ab8593e7b20747465f148a2e970a36ffeff57de3730022bea9a6764c51fe425d099e7d9e407e5c8ce429c126d4c8d7765d355de8f12bc467ae75defbf7731859c87de6ef7196b68090e6c2199f14cdf6f8ee203e7cb}
\pessHexLine{ce4182b72bd96ca4c0b29843f301373f7be266f51376bbf593efbb57f24ff1a34ba9ded56f6241ca04e180724706b9938e26024c883277e066c12b41ef6e55454679957a3bac3b4570e7d84e71732c9d96d2063239950d37cb35ef6dbb49f7cbcb5ae7227e98c86fb2f7069f753e462f9ec97b5c01a4561399c30f97c4a25bad5c3cf52bad121b371969eedda37f74a79e91408a30486e5be077582fc511d63d}
\pessHexLine{61b0d3eebba5d127a73677ef0c9afbc7c1b76dfc3dfa5c055aa18e31f6ae1065fff3564a27f6edb66939e2cd8b2c3ef41505761f7b2de2667a3c0b7a5b765cb9ef3b9086579686bddedd9fd6c24466b590de6270b3be415634eb6571d2b0a0e4a55b17f9da655309888f6031312f1b7cc530e5982a634e75d546157ac762295f90942f3ed6455bc5dc3525f704d5bb8cb649dddd9c12d80606cf61c6319cc61c}
\pessHexLine{67d519d6e9273480af56ccdd17f63e13863a7e240bb36d67af9df98fc181bfad8dabbb45b00a0e3127a2437d5339015be127ea46e66ddd9213c1e05cad54ba86e86e1ddeb66e82c4d835899db503ea54d68e1712837738bd32c9bed391ac1013e7f65514313fc8c4603d95c877bd18b3ea04493aa556efa838fdababfbdf4aedbd9312ce9d946d340e1026d4aac07f7194c73c353d2675dd237f2d1bad622d66}
\pessHexLine{d0fb46ef37169968765f7315b9f5721ac4c71826a5c5252dcc44cc4a5e1d98ee14622f2d309e8321660508767174f8f8f882156b7c3f2b1dae353a5f9b62c01fa9377a0d026965bde446d99cdb32d8b1bea17ee9630bcb8f8fdde0b43f85f2bb17a3df970e76d5b3bed6092776b0be572349f2d937f6fee678aee6d2542db243df5e57d76748a7eefbfa5b74124ac73bba4844604c0af5604f80e3867a6ad5bb}
\pessHexLine{dc7c34e8d45cc2ca9a9ddbe17e948040c4b181a53b5654d06228b04be32e5c5c5c5da8ae6a6d0d3e3eba42f4eeab907f7ac8eeafa9fdab2e994bae3a755e691e70d995d4f03d0b602b57a242586363b01cd676056645f6f4506f3a50eb0f18507fafc106c058c53dd0c2308ed1ba63f5c7fc8fa9f90db401ca6710fba416dfac21bc2b6f303df23c9e2fe8c7deff15e2bf504b03041400000008000000210060}
\pessHexLine{d6e8ffde0b00000e2b000029000000757073747265616d2f504553532f44656e7365416c676f726974686d456e64546f456e642e6c65616edd5a4b6fdcd615def3579ca28b90c9888ed54da15441254b4e0cbbb6a3115ac3823ae09077662873488a0f69a434bba068b7458bae8a7411a02dd07df7e9be3f42bfa4df39f7f235e28cc689ed04910599e4bdf7dc73cfe33b0f729e0465a42c2b2dc751e853384f}
\pessHexLine{93aca0e787c3a17ba0e25ced45d3240b8bd9fcc88b5f1d2e945f166112df3dfd79a6d22cf1559e3f48f2a26ffe83a48c8b309eee87c5308dc2e26e9a0fae7c4cb0ac5f9ea8459ae4ea94cc925cf9c295756feb27d64fe959ac28e0955b5eb59466615e24d9159e172a9b87b1ca699c14334aca222d0bf2e280fc99974d554049aa328fe9e596758c75341719919fc43136caa998f1cd3c8d404b6f549189bc4b}
\pessHexLine{2a1299907b7365760d556e5dcec030f99197e7a1ef454c2c2fb2d2c770ae77f7d2149be7cacbfc1915a1ff4a612b2fe3ad202815b8743c53569a85a01b81ae5e05363c1f1bab4941412862f0704cbdce6cc1678a7df51179201f297e60e5e564122ea8f0c63819ced89e3c4932521e73918560d570579419c6c6571482af40f949a0321702aa18cc34b7974916dc33c334f7fc2cd1e3b9f0af398b9362c09402}
\pessHexLine{3509e390791ec8c17079a168ea158666fe918832f20a90a74c9d9721568b7455ea657ade3c0d2319052d355771e15a5bf72c2b86fc73c846f559d2611c1c27f8635950764cb99fb0ecf7c3e933d13d74a2079aa5fb61dc47e80914de47bf76942532f58c5f850b1668dfd0b197f63e070bc7190ed4a2d9f2a1bd20d0e29381e76c269f7af9ec092cc562e15eb0b420ba2453731a8771309a7be9280ba7b3823e}
\pessHexLine{dfa37d7a493b747c95aa2fe8e4611817b8a2bdd3e67abf75fdf2d422fc9c1c283f0cd8820ecf79dc4e418225f2d2217b82eb9774f3fb3fc9933d3c99e2c99e3cd977684728301f3c9c627e19d335ed7e0c9b49f911085c3b347568b77ed2cc9e6084767661432003c789aed8f546ea7c944c460007d83806c02dac6f86ab1ca0021fc0b41339ba9e3258a1519725a3a79c5a9601173a80ed81ac75e1c12bd86b}
\pessHexLine{3e7f414fe8881e3772830e3ec99232a5c7a75de13c6681d5e27b81d1a7098c352daee4a63df54567ea517bead1d2d4a35346bc2df62b8233c382356cb03f97b976560139f698fd248b059fd89dd985711ab82a669d970a8851b069b904d7890116f0aa5263037c14c0c24727fb0047357627b07350038e2b104e46228e28d7660cc08ac7a2f39b2fbf860d689a86ca1038af8216110e1a1ea3cc134c1dd2fffe}
\pessHexLine{8c99375ffea5b296daabc87e96eaff5fd07fff4a2f1cccd8c51400327dc676d1a357ad3e571fe58197f25acc7c819d8ef8e2c821de515379848d9faa970ae623f46ebefaa7ad591678de2f83a92a5c1d25bc08d446884734e27f8e1babf76ebefa97d5e2d79d8b76ecae6bba651c026a05436c289c3e731ced07468dbb1f778fed0299e6f208c2d54e61ee88daec094ab83a9260ce5e51cf224dbf643fb3570b}
\pessHexLine{a942fb2398c885ca9e7b61460724ead40a2c1d37cc87c95c392dd29a6bf7c28b9aa7b25dc2db252e7bde77d9d5712aba276e1348edcfdc28996ed30774df19907b5e7a7151ce87ed30ca2c19d37303aff0dc3cbc56cdaa53c7b22a60d4e63132e1fcfb3678db385e47f63ccd710d87bb46227719fc1e222830a4deef16c51a4ddf980fbd11172ae3491205462db8cf2ee964c9ad8cb24ebb30df759ad61ca6d0}
\pessHexLine{0d7f260cacf09d91075bf4a64ad64ea25ba63246086614fd01dbcabe66b1420efbdb6bd6a9bd863e687c7c9bdeff0ed6223e48efb7316a85ab6e3bf5913ba17fd920c6f579750660e0143680b8a6f078069dd28ca9188008f3276c5da800e2a98284386be22c800e2f38a1946494ed322fe7c2c2df1cbaf9e3d7345a677303aaa88c38b96eddc66164ee40af3dc8b732d8da762082f18260740d5f1ad0538f91}
\pessHexLine{32875d0641eb6e5e46adbb6482cbf67d2cf6abcf6dc4b1033937f0d89c6a434459a350d10ea9059c6084da69c42cd0cc8d1ad1cf790e581e458a39e7ac2de6ea6a6a1252c3a336ec7c9620407ed816fc2a03e17d01239c0887c5157b5a1c85f01e706f590ae1a74ae2386d320ea51985fea4ace3322d26a9b2decba95d250d78428cb4a9f010abe1cfc50cb9de5467574014caca7845fe54555dc890b3649a79}
\pessHexLine{6c44cff5156477462d6fd64796fd733cfab5e20a9147d8cd7e4b679c22ccea6173b1ab2f8e65c333ccb8c6d8835912fa72bb327b7a1483cbfd6441155b48a6969fb5732bbf8e0b55e1c15d01957189efd687ac889d55ec55fc5e5bd41bff3bad05176224dfbd4ff62b548b1513c6123c2eba87d0b89c52a3b4a09b24509c31c3deb3e0f6c9708aa1211297735de36944bb7ba5e3a6b014b69e76dee1bbdba74d}
\pessHexLine{30a80e5f670edfa3a2ed1e4dc8c6cbeab895456876b44e5b8b31d1d3f94357294b0a6902c2eb2ae696521a5277aeae4201c7f5eae083564830ba338a19d026f6574db66a205c63ef756e21a0f2089187f7037e6b796f21d7500ba9ba5240b60ab6226fac2220066a304d43100418544a5f2867cd014f56608910ddabd4f16eccec8d0088dd5f0e7555f1301cab2c77657bae8bb49b6f62ce8d9b5ab74a8433c4}
\pessHexLine{868c43fbe1224528846ace9c96f3b645fa8e1d78a745a552eafa636e90f99bde92db35958ee7c2ad72447e54a017669fc6e57a41a0eb686dcaeb9c6da354fd962399449bdde91315abcc74aeb0465d54992d373407e255992a73c5f1182118e3d915852d1f346d55e964aef3a80d14fe36e268dd0c1048119e7e0315f21d9db1d3ac350d0993abe854960c4374592d5e614a009bef0a69bbe64c69a300276c6c}
\pessHexLine{ee1c1dc35e62bb31619aa84b2ef3f361125d74424ea724ad2d6e3353ab0e5b0ff5f877c7c81e68cce51efa96368b34d3fd65d62edb9874d1e6097797616f5376c4015d86a6b566a03b2f9234458c402218adeaa47172d32bbdb6ececd91097f725d3adb296d9f0299e0de9177477447c7be95ef5aec6f575ce51111ad28c7f9fb6ba6755d3d26ed7c4d848af3f9234dfee279e7941b8e8a67ea8cd5c1d487d24}
\pessHexLine{fb979c711846893b0bbd7b70bda4f719addd69642a06d5c0e3adcd7437828572b05628281e74b1df2f195ae4ade55d76d9fc441bf96672b9cda4d9c3b411567470aa7e820085b6f30672a45d1771bbee40f8798c981139e0da901e27c195946e5ec1dd35a9c2eea34e8da23067136397109dfc8ef284df53654cabb781c9e0802025cd4f99bbe2d06a3e6e85fe4a9ca0ecde1fb47a06afbb781b793d9d9c1a66}
\pessHexLine{e1a84a7aa24d17250caaf319d0aa60857eeeb8139c38b9ac5b2ab7804edfd6d946cd8053a7b72cc95ed835cd0f2e67173994104f8b99d36af4b7de343232e9a255bfb854b5cb73598b4d2f38f2253456cd1bc9fa8da8005485ee4dcefb8ed0c966206cf402ea5a35add8d0af5179ddba142e5aeb3b6dcc6f8b5f3f56f80a5a4917e47f7aab9fda8da94b69dac668d25a1e2caf5fa7cfdedaec6119456e2ee380}
\pessHexLine{0a61493e1620fae63f4bdc2f357a35f3232f8aba0c2c37670dd7281ac360a4ce4ffb4857febe49b6d1798530e8244edf8ead5552416a813251f12bd1c1864dbb3582ee7b5d5091eda6692d412db5c41946f2d2e7af3ede3a8ed83321f521e6560d037ba63fc6d8b96bb5de93de6fad7c885520c803772dde92ae44553eb9e1dce39e71bbbc72646d8d75db55ebf21efd4c76a86574170ab633e006a359f2d2b4}
\pessHexLine{bc1b236b75f461254bd0886cf670598ba97c85f3d6b5b8403e411b25a686f6d80bb0e29b7f63a5cbdbfe9d70b14d377ff807b5544032babbfc687be300e45e2a8df1929b2caef83b840fdf883eb460fbf40159f0f19a4f0eaa0f9e9a4f0eceb5dcbfa013f36eeddca4067a6a2b0508abef94a4b6d1ad277e1fa2a6889ccd342962b81565d205dcc7c65ece34172b2a195f363ce27a2608a74c61475e6290adff}
\pessHexLine{7644712033dce7117f8f73cea9977dab93d231a4d546b4f2bb30f759865d62a4509a9f7595d0c644d8125f6b47e9744995d7118059e09553ae2155609ca9daa57732eb0c779f6a43acb6b0ea576e2ca535eb0e17e2f86607e9748faf08d63cf50c91d507d3e6321acb4bda5154ed4eda451c7e8b9556dd042d53795b26e503acd87cb8402bf8d3a6f5fa675ffad86125e7f54279a56c160b2274e2e40f862dae}
\pessHexLine{451af8ad1dabcec87fe0fe653750509bc9ca84be97b2ceef7a567700b7dea6d357144bacb3ad2e284b72c2055605a47cbdee73c0ff03504b030414000000080000002100e31c5c96120a0000512500002a000000757073747265616d2f504553532f44656e7365416c676f726974686d457865637574696f6e2e6c65616eb55a498fdcc615bef357bc2097a64db52d1fc768c333b28218106225921140834683}
\pessHexLine{4d169b85b08b1497d924013918467c4b02043919bee490fc8efc93f92579af3616c962776ba48c000d59cbabb77c6f2bcebe4cbb820555b72d78027c5f95750bcf9fbe78b1fc8689869d17bbb2e66dbebfe0e2797edbf0242e7c8b7fdfc5a2edf6df0b9e95f5fe45595cb13a08bebe643755d9b035e82d0d4b5a5e8a20f8ecd1af825fc36fb8e02d839c372d9ec21ab8c6a380ddb0a46b590a65c5ea98d6435b}
\pessHexLine{c7096b82e05cafbd859a25659d36d0e60ce2a4ede20232452d29e246f209691d5f37108b14f62c6eba1a49be567c0665d726e59e354bf8b66d9058d315ad5c294f82b8663818a790d5e55e9ed1c47bc3e8ed129e94287bc3a52c356b632e1427385d555ceca046a59e01bb6202c9c759cb6a88a1e91294a2c9ba0289b75d2de439a26cadc8cbe02552a9ea721b6f79c1db5b28e26b400520b355c106bae24818}
\pessHexLine{c7059ec1f1182b7ed95505b2f065d089ae4191b30e8fa271d41717718b5b05c37181dcd5b065b06382f48c43db5bd401d9b5607b242975bf0c1e7d160402c56f2a528d071b4f25f7d2ae6832014d82bf52b8e0bbefa405cbba5113fd5e84938fd23394d633fc32aed898828bcc9764b42068daba4ba4b09623589cc319bcbcad5808d739ab5900f05b0d21358e035a736784c71687cc0a9c4a59c2d3785bd0ec}
\pessHexLine{37e6f9e96b670519e80cbe26ce0d61450fe734aeceecccfd8f7f87739c50281b8e3fc367784a880982b86d6bbe4544c02542ab8d45823e64855a6a86fb01cba66b29c72c5771cda5146fcee1025e69d1dfc1a591f87cdd3f5f38cfafd648b11404bfae95145296017a0fbec2a5ab11a4b020917ad59f87f84a7a4113ac50e87d5cd11b5b16f27fa59c2020821765275284cc94c2628b23f73ffc4cb49ed765a5}
\pessHexLine{48ddffe5cf9047b0907a7c829b5bdcba545acd43b3e3fea77fc13608d031cb9aed35d71b0c4918854e607e91e1c8b9b48d62000f06645cd1596a3a19ac9448666091750272587d85530b232672152ad6fda85fa2720c671bfae7533b7ad21e1695d16aa8e5a7778b9d7028c514f42b094003f9157091b1fa5b0db221e257f0c4c4524218ea696300bf82cac13752497b54af8034b0210db4ca318d054880cd1c}
\pessHexLine{788eca25d5bf904aa814e550db024d40c0c0f8856be2aa2a64dcdcb0d79b32d35ac50984745d42467c5fc3e5000d6b1acc0a05463445e5c7620f888ba19e2f7c7a66cb3e4af4fa664b1b1e06aa668e135b254b60f58acea57207a872d5ae3da0d7b792644ee383f78bf571819501d8522b2873d46f7d5b8f64a79a63874f0d661c4c72b86c6895e8b8b30c0c57d50c7384d7723a13bfa7a77c7c0bca111df98c}
\pessHexLine{e5a45535839f7e0a368ef576d4826d4e8ebb33f21a031a45a9558e19adfd9023a956c3411f6837647c52720c5b2f7d3726c724d03644cace280ebaaf5b0b158983cb7e0a734fb9e7ed204b7131d1ca763e7978d5d0a794454e5bd8d2a49fed011dd914e5261d4bfffe877f84204535c22878e7f894e4b1d8b151b29a9a7b90b6363a4a4df41ec1efe27699c40d0ea429c19fdd60fd0bf8b229188d01fe42db49}
\pessHexLine{e1303e60a9fd08d19d4a69dc3a312f391e9b9545515eabda8f53adaa6ae98615e85d38cc6c8d0158074e73d29edf90524cf07e152a33bc924163540b1cf1b6c51d6d0ce1bfff241a77a1d7f91e9aaede48bb5e33becb751cad96e66df9183ea123f1219499dc4e7ce1ecdaa0f082edd4e67d5798f785216417201984c9845e3fff45e8d26dbabd450dfd90dd35e29738b769f86e1faff5240a97e847a01c8ba5}
\pessHexLine{d0dfe02eeaa5b943591e0fe8d18f8ac248b561ad248a8dc3ae963ede2f5290bd936a333fa90dcece207178ffe35f0d3d5206d28cb4d91c8971743de05673e6867cda5d0ab6fe5223b97236c3bb51f2335a3563d2424e1835f37a08a7fb6448483d5a7d1c02b00a0d0af115b8d5c7968b947657aafabba3da4729432d093fa83a89247d27e3cd25ccb5136d0817a89259af8a94342779418833590fe95ef92185}
\pessHexLine{7613abbc9875587d666be468821c7a40df2d9323315f19d146fc13ac66a3bd9257467c6a1fee0c5cdde03fb0ae9df0c47405d55c2a44c14c85591da8f4f502b4d8b852a38e1b598d1985226a11dff1e236eaef0ae256de1d64bcc61c853d39cf382ed3970532ec52a0c5cdf5ed1f94e647996ef15da5a52511de08958fde495d50ebdcd73120e4a0598f82bc85cf2355ab63746272608389ec316a071b2cb434}
\pessHexLine{621727f7719be4d0d79df2a6467bf65b6848d698d6a9273b413469d8659e49aa412f94ecde3f5826a77d76a5ba5ccfca64332fa5e11304ece97984534218d9a67992aa0979c77240ce853095847f852f698e75f1519225c1b66fd5c5a07c1d98d2ed3e5c35f451d7c87d62ed3aa30e5394592d0a27f8ca26e1b9b9336b5a9e3c29c9518ba56469d09708c797d34e5e46e298b6f55bb863e8dfabaf0237697a62}
\pessHexLine{759f2c33fd36dfc2189623a355ccd55dcd9c79abcfb54b6c102e8f8b18d9347b64ed1f65548fc08dd6a554baf2148a3ba8129e3f480fdece5ad62da6081e400b4d8c7e1986debb9361d0c86dae31e710297dca86b8d6ba1c0ef99991c5cf63fd8667b29b16725b6135ac81bc969dc1d178d7dbdd6137c2ed11f406a46aab692791c3a9a8e6e9ac3d7517cf6704938ba86f3b9443ad4bce344e7e1f1ce7517afd}
\pessHexLine{5c5db1f91ba9b1bfda064a6035316994c89833bdd220bed2ba49a774c897b537f54422703bcc19c8d70a05327fcb8f12f7bffc5be78efb5ffee380d04f77b6597b5f80f9203202449397d783a6fb723d6a78576828f92103a1e1b0440a8a64e3484f2e84f2f80a1d4e580b6b14fc4c75e076dcfe587a7a4084906f27c46e681bd54b23ee5d0539bc5143e0ac14051771ed6a68ea42f3e7a819754f99ab0cfd61}
\pessHexLine{4ce862af61e8d7297dae49584a9f1d64a57755fe89be5d912fab0f3f59cc0b9a2db3bece9be9a66d378e2e991da8874ead0efac200cbffecffdc50b361d740ed44f680769a795b666aa9b38fd04ca3b1d20dbdada799dbd7d23e1b34b3aa51215c4c3ad3710189f25b979ea990fb12329b6d686d918af43c65aae714b74c754ff0b4c4066e078ab30328344599056d362eca7c5f859778b818de153b978ea75e}
\pessHexLine{197beb0ce5e7ba94c0fcf3001e6c25b2839506c8f8838fac51cabe292addd03d54f970e3ce59d3e30111af5ec2d001ee7cdb3c2adaa2e39a5e8f2952c8471c47ee7d108da5181e6abe8dc0e7084e872efd0a3b576d87dc7077f42ec21f8ea25322077c228f456dcdb880c7c9661c6cf6d262101b06bc47f29a6dc2e998cfdb792edf87c75be25012d2874f4e5d1c6e5767113887bce0c80da1bef8905a3b58be}
\pessHexLine{4c4b9771d932ba3ba49324167d98cb4677897df80da63580ef206f91fc91afa46c1075cae9f9a8a93f9b9c5a48c73444d432ef470a37f4dafa3a7e9f0f111bca2a9b877e7bf062a1cf491a0d371e23b9e42359adcaaf7a8217fa8d8021df8ed4abea266e91f717bfa28185fa1442c943d5099b5af9ce36749133fd7662e848adcbda22a08f40fd9f52d0dbc13f81f91f504b030414000000080000002100e54d}
\pessHexLine{d4d14f090000e123000027000000757073747265616d2f504553532f44656e7365416c676f726974686d4669626572732e6c65616eed5a4b8f234911bed7af08c401d7ca5db3d37040d33b2b66e72124ba9711dd48235aa6947665b9b2a9d7546655db839038c0a8e1b66880d36a392c027e019ce13e3fc2bf8488ccac87edb25d3dddec09a967ecaacc8ce7179191914eb2a08cb99397d358cc402479562878}
\pessHexLine{f9fcfcdc7b598884ff90c9e85448d537e1292b8ae5d3ace08ef3834bbec833c92760e7493e53224b1de7c1d1b79c6fc3d32c9d155c7110695e2a08c5941712581a404e5c602a52e9381791903816739865698a1424a88843c1f3824b9e2a46247145a6e7d0ea08c583244b7010e766c066aa64b1138a5434cc822c6148de03d245a4734026485f2a962a407abce2c512c2328e7181e2735e1cfd822f8d8c270e}
\pessHexLine{0a50f010950446527e87d696b890b8f3c58c4b540307f90259c74b2def3517f348f1005e97c84228c125949207ced48ccfb32c38425a56707a87f413cf397ae038294bb8ccd98c1b1b3fe3a9e44fe279560815252fb4dd1c27cb790a72861f017c26e63fce79c15486237aa05df899400fa468fb2c414bb0295aad714cc50aa1dffcf2155cc023b858e6fca35fc1e5333e13010d3c7f0daf26ebcf1713c761d3}
\pessHexLine{69c12bf8115f4a1891a11ec12b58bdfd03ac7ef3b50b23636d7cf9026dce15bc72e1d1631cffab1df144c2e61c70a1eb38010fad3987511a55f8a847e9e38f48d9817aa287a050bc805158a6b080c79f120ffa0295eb7a335604865f0d9f5b70d4bad27433618dbb11bf1d84caab10814e9608b5654c748775b659e763ccdc4d109400e063f8a451ab2b09597ebac429d954d18bd5577f5f8c21a27fd5eaab7f}
\pessHexLine{d0b061e0253cf1b563bc24470d9018424ad1520dec7a1a599164c65985a5d621601c508f356cf0efb039f22c2f631ddf3e7fed139fa1e0d216d0907faec3f1a53184d75284d1b6715cc485c58d66565baab886cbbdc426e4f388a588e1d1eae60be871cb78072888a76f7958b3c932f16719f72526d54963ed51d7dc680e3d8bbe37b1536be1c965921cb6ae4954b56591def4aed6b5a96f80658f603bf207d9}
\pessHexLine{dcb01864ef51bfc191f743f780d57ba43329a4a214b24d57d3ecb86a7d27f45a4b1313bd87f8d656db6ea37484fbc033437a601ed05b9ece827ae205be5294beddce34939a76e5454d41735b9071947b18408d94841d6271776135b25aed3b36d68b14ac7effb67ed3262aa34c2d858f9ebd85ecc6c5f724fa688fec6e8b2634700ffebb3ea91a9f54da1b4d5cf085820a3f25165d58a8607571b999aec7ad76}
\pessHexLine{3da958c70e553a4539c3f2009ffefd4f28b0c829329bbdeb3cad3049db74ad9533e0c6d18d2d833e60f5a77f99159b04b727ab2d821da61d4a35ef5b3853c7d6dd9dd9292906b8754f8d018ff57a001176bc49c55d0a872b14e0b1e4b0baf9ed9af717f8395d62d29658424624714bd918bf838d7d4820578c016b621fb1c0275ad275646cbb927ce4b7be39697dd878787b5d3374b286217a8dd52fe5e0a89a}
\pessHexLine{d4631bb05b578784c5345a502dada5b74aa5993a43bd7892ab25aa14867ec8d07646272b48b4d04f038d3301a6ea256da5847f3eca46066fa524efd899b50a082e0b649a8ab9741baab72867ee987634a71a8866bb5cdddcc066021af781b467afd3a0fcb88164c42a0e51c2721468b47afbc55e5970ceb9d6c93b63b9bcc8f4949ecdb6260e607cb75837704f815a979e5b9bd2f61e42b82bc2d8e0ab53016c}
\pessHexLine{55563a9b5c0b69f42330b13c47e0ac550ce9bc206a4e2d6ad514161b6989d6cb3c16ca17a1844f4e3e3550bcd4269ef441a4aea7be31906059367007bb1baa463b4aa84d6cd91aafb79c32d0d90bb6b6c61b5c908d372b8371d7dbed0e3a1808fb3335c966735acc43d524e4eef3068c3627d81ca719d7c9f2925eb7877902b8c293bc3eaa9bcdb47db37dfe9c8adb9eb70e624fdb9f5a2d67a62de351a7c316}
\pessHexLine{3a5ba57b5bfae8039285585b168dfa8fb5c8fd4b2cec15155787a1de402c66528a1923f3c5a84dd8510309d2bc86f140241b492c9689058b675a091fd7ed3cae84f678d2a63e80320db338e8b59e9db117876dfe3458d4c57583c7aac1a3e64b2ab54929aa50a271dd40986c88df1fe8a1692ef49da77ccb9f48f86b2aae274a72cdc48ee4a58c4856759faa6ea819d2167e20286cb2b05171bf39f97ee3a23f}
\pessHexLine{3030b19ade94db8d917af5ff6257a8b9dd5388edd82dd695fa7fb87d40b8b5dd946f3ae04cd3d5de25c0e8aa76e648980082d131fc1caedcf5f6ae1ed8be87f034a59fe85ae1ca357d8ef5595ec1a5084a7ecaa63cde4de289822b10ee611ea6a0da358bbef932e733a4e6efe3e66305ab39bade432fcfe4fd933d86ca7184bed798716875f053fe338ece6b2dff083eb7af861918cb6d3cbc754366d7921340}
\pessHexLine{d5841295504b7d9e6f9c7fcaaed724d0cf1defc37ffe3ccce75da77723f75aa8e8a7a908b322e975bd57d683eb8c5d972ea98ee022e2f6fa08e63ca50b155edf4e8934e00b735bc582005fc79a01867050cee862886e74eac5e6d20903cf83a3076d7f9b08f934cfb7f3066e2b5770da04cc39bc7f6773a0814f74868fd4fdef345c692bd2d3e8fdfb77f4786e9fceeb652ff005ce59fdeeebe64476a857ab45}
\pessHexLine{a8d74bf186d3f90e3e42e934156dcb8d5953cce57ae5cdafa1ec4fcd25aefe0ba53db4c1a8eed9967acff352a69e4cf1f40444fbb4261af26b3a7df6f48bb322e0050f5e3251ec684cdbed83cc82248fe1015ac4eecee7f830fa3eea733022b4ba0da4af5c2f615424d0b6f606b7b5fd9beda84d8457f0c6c363d01befb863e22f0dfdef1ea3245dc7a0a468c6bf59e2283e4afbbd81d2da451f24d351b3f8b6}
\pessHexLine{cb770068a3979067a697407bdff840b5df7f6163fb047e8291451b5adf4d524bae618cf1dce13bb89a6a6aa9db44cd6e597bee657a64cd11d183c3a8167068f2d3f06d21423016549d75bd2a4c48a207d6dfda5b2d42ec430dd1cd5e0e891b95d56633aea132deb777935944189a92c514283d70d7b99907be49b0b32c8e8524df9be473d5ad9c235d55971526d2724ad5bf473dd6880a0f9babacbc2e60cad4}
\pessHexLine{49aef14120d89cd4db90d7e2c6a7e12c65b19f853e66283fdf9984b44044fefd3b8f6ea1755794c1e53614262806d26a4468f977b73dbda5d08185fc48ec23f32b07e75628703aceefbf69de8244e76432f0bcee7ce81986f6bd76b14f8b3f67d4c4c32229a55f8accc177f70edaae98ed40638aa87bd06d2c46676e3b832fda26353a4a152c953e4a1abd705be7758832b3c6b5c1aae1626f6e587b75a33167}
\pessHexLine{db8df52d71b70533ee3d808e759a1c3765d4044a493f6389e68ec3d340ffb7e7c722ff05504b0304140000000800000021001e8a8c752f0600009a12000028000000757073747265616d2f504553532f44656e7365416c676f726974686d466f72776172642e6c65616ecd58cd8e1b4510becf5314e2622f6307ae414124da8d404224229138acac497bdcf6349ee99e74cfacbd0b4810015a8e20c199032f90}
\pessHexLine{139c79803c849f84aafe991fefacbd4839b0d26a67baabebe7abafaa7ab6508b3ae75159cf739182284aa52b787af6ecd9f4944bc31fe62ba5459515a7c25442a6d571c9cfd8268a3e3ee7db52193e032f6f785a0925a3e8dee49de85d78acf486e905a8926b461b2c879c6d402d216565c917b0f006c1b0a2cc855c45d1f38cbb37aec1544c5706965a1550e13a2fcaea12d20c6d4a3456c550b03537c082be}
\pessHexLine{a5e6269b6826d791e1b9f32606819e931e52c1d29497158a92500c4ce2132f39abcc143e255bde67bee5696d83218ff9cb9ae54e41a9f98550b5c92ff130cb2faf50d79ca56b7baa645536d970b1ca2a8a740acf3361dc69515d46884321bc232e8a0946410ea0df5c561624a814cc392de62c25e5975e9ea76b7c3525d3864795161c36980a5593820933a62e1040c4a29602a328c0d473d2eec19c46937b51}
\pessHexLine{2459c15143ca8792eaf315459830c4375504e923b17a62f3a7b4711bedc94742de428e83ecdad3d2087cc1bf0a04924aa6aa28eb8acd73def2ea82696157be7ef31aeec3f3cb929f7c0be78f85acf011debc9ec1f9294fc58284ce5eba85cf9574c4c137a2e6049e482242855909c469d88204c873b571b83be2e0ea87b06422af35a5a560b80c6c6e949e23e053405c177c092bad36305a28da47df1ed3e10a}
\pessHexLine{6d8e6184467065f7c36f63fcf3a4b476461d81dd4fbf028136bab9378e00be018483c3838fb0ce3427417ab71b4615814ab45fb0922a13eccfc8c5e650859105fca91605ff84996cea5942daac8fb674c0bbef348e099d71d0e67c9ba20914ae256cc9a043089ffd89b103988ab85bf5a1a05db9f22d828ff5f362fdc2556c0bbf41f6e6dc18a080d91cbb8f69000ea579078cf1cf7150dfef223ab248eeae7f}
\pessHexLine{747b6b780f3ea07d4cf1c2ee07eb012134b746b336ebed1ac68fc5aa9025960f09252ab1aa8f7a3da24aeeeddeb7d0ef9bb0c91f4f7d97717ee3d1313cc088ee3f20de1a6cdc704ee7e210e06ccf313a96041dbdacc30d3f7ad80efb34ea10713ce89ca7d1eefa17d8624b5eee5307dd27c3e8a4f4a26f8dc17d77b663e0b9e1012c34d685cb55501cf2dee017836f3253ecb389b294ea60ea8249b08f8b82ad}
\pessHexLine{30e575d1c03a8ce7bac9fb169f3ae926843c249d53b1afa12f5d285d1606e99350a9ff0770c76dcad19d2de6fdba71e14028540453ec1bc6aa3a791bcef654de8d107a63670a226fb3cd5f26063b3d8e9d9eae194afef3179e48525c309051229b48adebb8edc8956d639fcba9a78ad3926d6741306317f82e504793bc3e1abb9fff705cf25e7a7465a51564cdbb6daee4cb2883ddef7f07ab052f126f199bed}
\pessHexLine{725f79e8f2c15b1f9b53ee399440e69eac6c1b76cfe52edf42644308753475a2bfa2e05caab1844a7bfb3c9cec266eb89da3146cd315ad504cc0b7677dd40297af66ad4f7cbbc45b9f6ac4d02f9c5a59cf75f09e67d6732557faa15eb90169baf54bb3c4b4b9cc44cf38c37987aa03e9ac984f17790a35f10f8dec914af834d1ab1bbc6736fbe1c249376dba3bf62fb574dda9f11a6cccb2cec19582b137617b}
\pessHexLine{bfc52b2c0a964c1a1af7347c4393f36a8ecdb3f5d18936384b0727daed9da25b09d8ab6b777b5bc38a4b842f1757841809d125d9cef42b8e5ca634381e381f3a0dbe6b2b460c13bc81163377cd42bc50b7c8f0bc4f5c9a31b9e2ae5dabf8484c0a4e6ece4c351032c59c780bbe0bed0d9d78ef628123abce138a2db611266cb19875aa392135228b6f8cfda621d179d43feb9b0dcd2f80d0d77773dcdd725c54}
\pessHexLine{3cc1ded3d5d0e73a96f30552bde2bad1b0ccdb5ba4bfa6379f6378015f0ac9dd3794eb75cd6758f89ab41f5539a514dff27a414cf0f7f7413e63aa9b0fd1bbd03aa3c735f6e33f7d3aa729aa09ec1e2202663558a0bed5db226d9ec7ae9550dfd85d7f477c88ff43ad84e97fc0d0d039b4ddabebee91c625c2e3b027ee0be56ed6ad6c3bc59c09462b076d10cb3a07e6f6c01dec35e7860b6a06ac22f3d93cea}
\pessHexLine{713c337ec72ee74232ed3a8933bf390ac91dd16881c0a1c1b7d82cec8b9b982ab4afee57a01ff1d22f875c76b68c1fbf7eecee5e7d8fde0e39db95798532071c8e7ad54b3a637bcaa1b46935d1a3ad612e17f47be85f0dff02504b0304140000000800000021000049768690070000f116000025000000757073747265616d2f504553532f44656e7365416c676f726974686d46756c6c2e6c65616eed584d6f}
\pessHexLine{23c711bdcfafa820178e418ebcca4df11ad95d4989b18abd9636800041269a334d4d6b67ba67a77b28716d033918869d531038c829401018c825f7dc9d7b7e847e495e7537c91145992bd8c925b990f3d15d9fafaa5e4f6d8aae9249d274934ae5a4eac6b48e5e1c9c9c64fb525bf9a4ba30ad7265bdaf5a99bbedeb7eadae5dd7ca4d0b3fee84765dfd1bada6a6ad4f4c35936d92fce24c5e37c6ca738a5b2c}
\pessHexLine{f428a3936467f493e4a7f4b294949bbaa9a49354b02e120b6574855fd33912585255ca62df28379d76645a91b363c79d26174588dc51e1fda046a8169a449b97437e1f165d482d5be164316a5a554b9a28bd5296a8a95f142584cd3415aab299b752b191b5d44eb0fda425fc23615f59ba2a1596d6865f26adbc60d9a5a98ab8b1698d995267a5f50a6aa1e73b5379051f0ad9b2316c6c0111c6997a4ece902d}
\pessHexLine{cd55e24a01cf1d55525838ac25c96b9977309f26add0d0580a0bc7b575083cd92ecfa585ca17ad8446be56fa225906ce926825b512e9d310a1ea5a160ac1a8e62474417929f35778eecad67417a5b71401ed4445b6a994cb92d14e9268514b8b40cb4dd838ecaa2a494c8368db1c7f053d55171f351c72d3daf0c2ef78aae2c572eb91b85a7b72a826b2b5b4197d5ed4b390f27de5f124da396d46e04cb44a4c}
\pessHexLine{2a499f9ed2111dd373daa397f346bef3399d3d298a5fc2df869e9fd3d9becc55c12b0f5ee33e213a3b54da61259de2ed87c840ddb8b9bfe92fe5fbc5c2e3fec2e3b585c7e72b5b06fbb0e284034bd1aa9406b929241e3fa79b2fff40375f7c8b47657c76d869ef66f681bee4029a31e40b99c2ca4125a7ee03dd74ce62e19102588ec2ce58557b74f3d56fa91a52858baf68b53c4d123199b472b62aafe7724e}
\pessHexLine{7b8f695373c85ee1ddbe57db0beae0924ee85fdfb0922ffee8cd01365fa13282d637f87f561a05c45c0ef196d6441ff3e2220b7f344045ee9b5a001f835b2605b52921ce56baacd36a46035fc4bf12b6a44b7a933d4af1b39ba6dc5846f4d4b8927c1914004cc07e8033e3dd39ce902c7e4eda704332ba1885f2a599a83ad43a7668521ca58c007c6d3487b373dee7424eb9e1c0585930721175fc0e3e6a7c63}
\pessHexLine{189cd23fff44a7698a40c263ee3efef5c698866e13a01abdec25c88736f5610bdec685db8313b312728198c00ad3caba6ff6d8768defde836be49ca2d541593911059e7df7777e993da29bafff42b8d8454eff461b94935ff5f8be57bb1c8c20b91fb7bbfede363bbb92eaa2848116b9819c141ade65784ee610269a06b98ce15d3a33a6715034c56480638fdfa71fc70348fdee1f68c13c65b6a67269cee694}
\pessHexLine{0659e819ada11995336f71f0a797e631461fb68c0149553c34e71484061da5bf0eb6975098ed66bb7d7f38dd49a2745e753036f49c55ff50da97d4cbde4490af3b148bc265853cfad1230b4b9dc644f3a3435ef300f293c50ff5511c8b28c95a6112faaada0c4a3fc6220c31e351877b8c7ed9a0868bbb014db36560903e142aa2823ee29b616c492ce904b7efd27b74c2add1f72bbe4375e136d08e3d8a5d3c}
\pessHexLine{cb455ba01e6ebefe16117d675582e52116612fbf585b3ba2412f1599aac585dc9cb2d46f5948b4ea0d6b6635de6616bd4b9fd0e5b21041778ad84c3b8005e341ceed763484664bd8c3c89ff991329865c0126cedf83fcdb4704f261661608dac7e59a5bb3e787f4e69877ee66d8a697958fd2e4b75321fe782f94fc9e487f3192706347c02ed3bd8062dd1e4038f9d17ad99aa4a669125bd0049b28c03ff74bb}
\pessHexLine{ffb15e4b814959da7b67da5ad10627a35fe5ba77cb92888646787a970130869577d0bf0e9aa7ac79d1a3984c621a8d2b399ec21b17c5fcc0c9f04367034b68afe82c7a3f04813413315110e254fecc7007a9b2383311a37accedf89ca929027bf3bbbf7a099d9e82f1f64bd93fae149819bcea6783b92f20f0e3a47901a3f7622c6813b69083ca8dcd74ac8d1ba330d7b3e4f1d1efbc3db86f0da6afdb5e4417}
\pessHexLine{4999ccc9e2cc20c0fc41c46f358c314e44e90232eb0b433b4aef11531e62a3ef1ab1357038df027081e5fc2f21ce0fad43ae337f48ea307db8f98489b79a1985c26165c6d8e3731c306731b739d23cc6d87df2a4ef1e1a687d083cbf93f54472a73ef2bdf634fd7e5a580b8713dc5bceb5ab50419ff9f1c694e6015dd8eff304aa6a796b034078bbfcb36875d5668f86b4bcf634fa361d0009588ceba5cf2b06}
\pessHexLine{f946b6e6d873b53d3a4eefc6220eb3c5e3781ed9cfa4f6c2175630c11be0c5525cbad8c92460e561f6a129ba267d3073ddcf02bd8f5caf77db63a8ab946e896c88d716961ae75efef624663dd9de2a6e01643408e2d9d2be21c49ef7a8e3266ebfcd85ebf952bc88f2fbd53cbcf724380cb8c8e4ebb19a4ecf17dd8989e46dc0f57ad38ca38236285b2daaf152cfb8525377ffd45d612ba024a2089060d47ab8}
\pessHexLine{62d3f74669b840fd904235666c5fa6f4e5c1eb1041ff8d039e581f7ee8f04f9704f9505416be56aa8e085bb5e5a0eee6cbdf63d3320cb3085c0868a7d5566a7d80f3a733238976be983c267e8df2d4347cef195210c31a9afe471e4fb3277ce28d87d840b66f93ec7ed5c6e176a763fd9f37ffc778f343bbca7fb7812c86e29d73d8762ebc663d0ce5882c187264c50129c0419fbaac4f266dda7aacbb7a63f1}
\pessHexLine{2e0c3a4f122e93fb3e3ffe1b504b03041400000008000000210023ab2dd7060700001517000024000000757073747265616d2f504553532f44656e7365416c676f726974686d4c61772e6c65616ec558cb6e1b3714ddcf57dca21b299095649bd441e3265d154d0007e8c210146a86231198198e498e2da52dd04511a4bbb6409705bae80fc45974df0ff047f84b7a2f1f339c91e40710a41b5be2f3de730fcf}
\pessHexLine{2155caac297852378b42a420ca5a2a032f9f1f1f4f9ff14af32351edea7ba9e4822d4421b411e957b2324a16bbc61d73a6d2d551932db949922f4ff8ba969acfc00fd53c3542564972ffe0b3e473f85a54c270e06b9e36d40e053bd7904b0566c521a37880154ba984599549f2b42860a15895ae805519a41886a81ad6cd5cf0429e03539cfab4514d6a78068b0de46ea33a646136492a316c2d68f2145ee176}
\pessHexLine{a70dab4c53e2205162f31907a16d1c2c350d2b2065758dab75c19e73b15c199de44a96f0da65fe3cf4be9ec039460dc260424c140d065532ad4171c3446517aa1112618acd3439b89f24152bb9ae59caa36a3c0dc97fc3ce9344d6bc029d4a0ae3482c5fd45c312395761dfd1a2695ac28c5c6b045c13be0cf9812b6e5fbcbf7707901971fe011bcdad4fcde8f7082f530f8112edfcfa22f17f1970f332ade01}
\pessHexLine{3cc5f218ae4a0496284169350a91c44c329e63bd15c798e1e4194f45461b3e3fb5cb8ed6b8dfe5fb31fea57e0ce27cc5154fc0c3091b7874082287351ce267c4bf8287c00b64c28376d01c93abf8d28dc5f26a44d2cc45aee18bc74fa092aa9c574dd90dd758563f12c9ea127095e2b6c2b950da4424497946f52292d900a8889a17dcd229a65d9bef425419e533aadbc4c6303ab5b9c2d5dbdf5ddb459bf6c5}
\pessHexLine{ceb4afdefd06eb09d453dfb8867bb4c87a1c1a36bb21c0ea686ea69866681ee54d85d3e770f804caa6689bc3d2a1618d51c63bb4cb8ec73be0c32600756ee9103644929533db41d882ac8a0d9c5cbdfd350445bbe3b809e53ded169cd8b064c5bb74a979d62f0e1bb0ac6435b01c5bb06758aeb61638689b7a48e27e6df2ae36bdba3c3ac4644239eb0024c218288d33d7884e82cc908a97b67d8e8719d9710d}
\pessHexLine{dde3fdae7efe1337b4988dc2aa5801bf468ec427fa77848513c2ce754f421cb32e028a36447023015d20175b8174299ff642a9c3970e0947983066dc722322401cb05f7912d3148b4fa4d9c3a568a1218be803caa84ca3fcb1e0bb0bb055f465bfe8fbb0f00caa6179131439ad89746831a08cdcf4495c9741561167f6e8297a93b1d4c65c91ed5a8b65a5e10d573228866c8c1619b7e2e42d4a946ce9ce410c}
\pessHexLine{8d3f5d76eedd0ec56863f1193b5456f8e5eadd4fa450c4cfab5ffe4299c0b60eaebc132a84eb410b4a53e5b2c8c2c1f47cc0767454442322003fb5616297a02b0629d83670165b3cfa345ad9dd30b4f5d87183a67b485f76108a6a89fe5d55d2405d90c53aeb478f1f80496e60510499836e6abad9a0e66bc30cd7d7213b97f9dc8fff98209307d2c0c81210d84f82fa62334f99e61a56a4613e186cfff71f4b}
\pessHexLine{72841c7b269692e13863d78db5a23951a148b0759352913a98462f6a7bc342b828553c9abbdc71a465c9b1f09d10f8853ab7dbbdde03e4eedfedaeb593fceb3d74e89b61ef1d9b179c6c6defe6ddb614c4c39e70f8bec9fe3bf79419c3cbda7ae59c6220d80b5131ba2522e48330f11f9f6d8738f48a7e88ceccdb3087ba27090fbca0c9a9d0c78442ef8e3670832ea5d811fc6dd2822dedd6b3819f86edb70d}
\pessHexLine{5562cc5db883685b3b956338dc1fe42ed0e7b1bf76dadcf3d82da2ee32d916cc8b2d307b26bbdb50daa1a73d5b898e558ba85fec763e1ac3bf7d3b6b4da86f3bb5e29aab33d48010d6b9bb0edba7913468399828c36759d0d3834e4ff1e9b1a5980e9a3dd58d85b2c7c858313b70bd5eeaa16012e7fb9a190eab97ce7e495a19edc82da7042dea2acd8865623f69ba2bc835b86fd37ee2f3b11bd2a1e56d8be3}
\pessHexLine{ad6bb3111f493cfe3943029398e2e3963b65b54d9da67a456659d65f9c3098846c66bb6c001f364b052a2ff61a01d90edd7ec3a13a040aa3f3042ff405cf51e7db1bbe77861543bb5de5ad97d83a21a63e48f4e6b9cf59e4392d4303a608e4aa7d76f48d24ce1969807694cfa207eec9b7381fa57243bae1f8fdaa7bcdd708101a7b78f447af7a12d23356202fed777a0486a77a78c9b74f0d6d1ffdedc3cf73}
\pessHexLine{942a85ac4d596dcdeb8ff136a987cf3f494894cca42bfc4821d89c7f702021251fc241f0bfc10f0d53f7bbc40b7be0be73abd5f46305acfd1a8efdb4ca9da6f69d44462f40c7869d71f235e28b2c5bf879583f05a39bf7b57ee69dd38630de0ade2d7d8ba57cc45b9974bf0278b91c7ad0635078518cecd2eed557fdfd25eecb4ac70c970e1cdebd7e142d1d47ff24a6f411f28adb5f915279c6d526dc6a33a1}
\pessHexLine{53a63264eb06f55871966d0289e9fa6ab70cc1f544d92fc4b36b4479a7fc5e97bcd7d40884e8f11809c8d841b35b79ed927007d4aed9233ca73fb67ab7097e6221ff7ff57bb0868d9bf0b589e17c971baab83dfd4e22dcec3734ec1647585496bc37947495dfc619dea0f8f32ab37ff6fdb4fa1f504b030414000000080000002100aa5f46702f0a00008e25000028000000757073747265616d2f504553532f}
\pessHexLine{44656e7365416c676f726974686d4d6978747572652e6c65616eed5a5b6fdcc6157ee7af98a20f21536965c94910d85151d9965ba09263748342a8a110437276390ac9a17859695504088a2268df8a22419f8af421405ba0ef7d4fdff323f44bfa9d99e16d97bad6061a2432ac25393c67cee59b735ba52aaa13e1e47590c890c9345745c55eee4fa79367222bc55e325785ace2f4b90c4451defcdeaf78f689}
\pessHexLine{881ce767afc479ae4a71cc2c4929c24aaacc71b6367fe4fc98fd5c64a2e0958836f342a682a5f2bcaa0bc1d48cf1b0aa79c222e2bb19c88ce5850a4584d5d2713e8a053bad7956c98a57722158a8b2b2c27dc938c867f25c444c9c8bb0ae7890089671b005374803fa12129413678fcd9bed99d95e669138673cc33d8f223c4e782012089d406cc66997b010956090e73193b49b96d229a02f440d55240a3613}
\pessHexLine{222a5905114b9ee609948ba4d69a174b23759d76da4c182983b7552152275429d9cb90f3a4103c5ac2366a0161c808a94a85d6326bf4c342598721b482b467506b73cb71329e8a32e7a11873cea131b2e3a85c64ac0cf111b12772fe614ec650f0af5ee8289fc86c8ccf013fbb06232b3c56a061565e92d57fc1cbf8409615a48679a1bff5590b95052fa47ef2db23f6887db4ccc5db9fb257cf6556e1921d1d}
\pessHexLine{b357cf4428237a65ff14f78e138919c87911c64f540d4bb9876c0ad2cbdf7fe9990ff66897bdf70e7b9b56b6b0f613b6ed5932edb2a9bc10cc3d59a3d97eb043541a2d50642ed88921cbead4188fb953f6ed176b844435c5ff6fbf20e86f6a9f5b8c358828555dc061b26401094d0e5fc2cf7d1843653107c24e6b5549e060c2e06c0b1d4bef0746e380f5747663ba7cc03e6053cf61f871e3000fdc40bff057}
\pessHexLine{8f5dfef16bf67007f2697390dc7413e8e77d436a9ebb100c5c628e73179fd2bdabbd39352fd6d15c54934644234fa929e3a937d9016571c65ea575e24772e1f3b254e131e3158b83966941c21909ac062488bb268911be1188b13a9ba924ea4bac1fe77519fb2107c4e82e4b244e22a0883b718e03eca72ad2cbd8d8e9cca981e0075a1d8320f8f564cca4b8d1610a0f0eb5a4c6d3904c6ff83ee14c5b175cac}
\pessHexLine{ccdaca46a90e7027cd2ade742d88f4bbee2ae83c6fc50d2fc962fd373acffe0d5276265ad1d82d637536606d2966854ad90bf11b51a8492698efb55b4db5771e341b7cd04062cd98d39624228abeee5a75d2b0958be779b2642e41025697b3d9e5ef3ea3bdbc499a17a39263c71219881b2c2170a4c7ac2e653667c61b9dc4e294f6bfafa177d9cebbef69878e20ade53902b4991449e4938cfab6806816fc90}
\pessHexLine{e81897b4c45406bd578e83d347e92a22ab18292ca6dd474079684179b882508344b70b536d94d27a1fb25dfd02bbbf99b6cc89757b61e43e207d0d003d2c0670bb86797c08d2b756903dbd0de1d4125a1c74761d20a28f87011a34161c1e048558b0a7b192e120ddec326437b2e7c7302dfbcf5fccedc0e026ede8477b5525d21ca6fa442cc1e2885d7efe6730fa1a108854ca41fa8818940863471e6dd3cb50}
\pessHexLine{061654be0852fef20f9fb10b7c5a914e36984dd72e8a8f678619ed62f91a912881c32d17936d0fbf76bc066d541fb81fe694c4997b446a1c69486011dc22bdac19d015f474677586dd777f3a10eac29b70ab20ed3cc0a737cc0946aa49c88b4847e521dabdfeba67d2f0fe798eaa5456d66d5b861b32738102aa4219c3e6545d5231d65498263be3d832b11028e8e64a35e523b41a66645d378ac8c782df1469}
\pessHexLine{f7f7527bb8fb7aac26224d4377a4709797faa6e96528c3b8ef71103dc3ed7ddcdeaf2cee4268a45aad44fa126f7575cb73e27e7d2c221e4d34bbbb1c9b96f4aec432e5d81deff5f4f9b23d0beec3ed4e64ca279d8c2d309ebd11a0b731d864d876931690af7133a3eaa010f5f53f60340e3c9db35723e663868647a28993d5d24344b6e61a83c0cd59c81053220553bddd6ae0d6c782b26df342a68ad487345e}
\pessHexLine{0399911cf4825713bcefab999f09ff022907cfdad4330cccfa47f3c249005cdd612139b0a649de649cb662d15bb7445dae1fa33bd41535fa761dcb5e2813c5a8025245d7565837a3b2a853138cd162501b8cea1c1d850e6eb33a49d0b79e6de65c22e8992e54d2cb8380d64f37770f68076f3cf1bce138a9830f0869a1ffe266a3f16a1068e84a3a578f34b3034d6d327b1330f5413136a8d90257bf14cbb2a7}
\pessHexLine{ee061e5331b2d026761793054fb0694d9fde24e3d55e504213627ad03085332952eac66cff9c1cf5b250339988892a225188e8a5f6340ca99ff676f3bacabe77dc3e06fbadae924438a386968abe07efbc3f1681bbb83628527a4eb429ce60a08b536102a8ca9027b84e009efd1e2cb401a0484e6f0fcb85d79e71e08fbf1bd6df9d74d396b2fb834a16628ffba85f7f4d52d89dac6d5a01bde25375e3db51dc}
\pessHexLine{c075f630e3ac5d1965c7cae66ba26cfc7c9c860e0f1283392584eb56c95c4984b095f2e591ceb526c976ed8b9c41b30b8a75b0689b8a458243ffc01b4bc66fb8fcecb592c192141525fa54c80529f5d36ffead3b4559095f9ca2259ec112628351e6529938b6e29a6c315a67ae1f349d2fc83736ddc01e9d96e03ed9a65f3b23db17721e77fb53fe5b11c0ece9672acbc49cf9ad87523d1dea834c9ce742bb37}
\pessHexLine{53d681b627c67abba8fb7994db662e9476ecdebac2bd2330ee9dcaf5fdbb5ee38e1eef4eeb7d3ddf77bd995f980900e94fa26f50df34417aae0a494e6d871aa935543f9c6ee84eaaf13939057133ec22f420048c46eadd517b5e1f3aac0acd4483a1c0d3c1e4768e012d3918d58d06f3cca2c6627c7fa42833ec7da204044cb5b387863a033ca9900ce035356333aa958ca4fa0b03ebc5f2b1b1306fbf056866}
\pessHexLine{93540865424422d2550e35d485c845a50b9fd2f460ab835c330b1a4e31861364bd345509bac3ef524b6e07f22ae0814c6459c9f0a9caaa4225c062552cbb6efde64ceef6ad7842bd5b5b41f656dad1eac9f8a0da8abc63b0b5c2b207b1eb4b91d119546f78391c475d3926bd5b07f0bfcc4a6f3b501feed99baedb505927574fdb60cf75045b171090b5416d1de09a996cb5329385a0baf56847603d07ad4cbe}
\pessHexLine{28685d7efe27b636e3b4335f44027a6cf9d3f1ef3ac215f38d7ad84e887b13530a104f9b794ddb00cd2a1c28ea764433f5092181e88bceca3016f455e87adb634ef40f5dcff7b9eb7177bab4f870a4c9b151ffe61ec720ff8690eb5767caaf62594465ef145d4dd40d7652bf54a92e124d302869e3d1e67daca6b7f05c2b170104e3d3612d6e27162391fdc446a50a1c4b63c06b327f69a22c058db690f4ec9c}
\pessHexLine{762f4946123b0e6e45921b09ce6495412514d2f4ed69c1781148ec5c2cbb712e9bd7fa8dab871aaaaef2baf2013119fdff646fc374a165d1399bce0fa7d3f3cdbf46be627f8233f96bd280d0de67bf68817cbb4c3e3913baf277094e44bddbfb2ed1c6fd01273bd76f116eac342144a28da0b48925497085557c8beaf5c27be0068231b523a6d8c495a18f175da266da1a975ffda3352a001e907f6eb22dd84c}
\pessHexLine{b6376c557f2fea1dd09bcf9dcbaffee98c268def15aa6e0a82d782ea7681514f2f8b8528e1a89cfe06e92ea0b6e9e176ca790672066557478aab36eb53936d1d4764e6d7757f98f35f504b030414000000080000002100a2e54abe10080000f21b00002b000000757073747265616d2f504553532f44656e7365416c676f726974686d506172616d65746572732e6c65616ead594f6fdcc615bff353bc221752}
\pessHexLine{96567faaa8811d034d93203dec2686b63d191b62969c5d522167680e69493d15412eedd939e652f4f3f843f893f4bd99e170c8e5aed67504181287f3feffde3fba94695bf0a06ad7459e405e56b26ee0d5b7cbe5ec1b2e14ffaad8ca3a6fb272913f346d3d79f16bd98a2617db5bae645b274730fb26af79d204c19f5ff3874a2abe024ba2f038972208cecffe107c067f17f946d625d49633ac5154aa000fa1}
\pessHexLine{c938b0a46959012931878ad5ace40daf5510fc2d73775955158fd048e06f79fd08ac697859353c85aace4b7e5eb0352f8089d4be4775f2267fcb913f4acd64919e06b9488a36450b61cd5258e742cde03b29d333fc13d9c832571c056d36a83da83649b852a72088a156b36e8520ea8455b3e0ec3c08042aaa2a86064d38e7956787acb838100df3ea1519f257a6b279aeacbb979cd549f69736ddf2869c7906}
\pessHexLine{5fa165c5a3405dd1616b297ffa89f38a94726e23af96e8970d1a045c2432c5875c546d030517db2643ab51f9946fe03e4f9b0c425e143087e7f0e1975f23f30b9ebf043a7d86e7cfe0ea2208d07e59f392dc94b64913abfc1f3c2e38844bbc42572d79982df1cf0bf81296faa192f7f8bc840ffffa2f5cc18f74156504803f487a02f36846acf4fb4e220a5f3fe2958c61fc32fdfc3d6b668595aa78b181b97b}
\pessHexLine{5fb6859680bc482afe263973c3d692e29d18c9e997dcc4880d547dd310ef6ce918b55585de7b3e66e169be9f37d7bceb7c9b35108336dbf1ed5c60142406a1b554f3898cbd50dfc36bbc1ab3345dbd00fe8049a18d9b353513a4b0d5d0f1559d063616b3b2aab53477a3d05776c1d551f4ae9425df323fca783ba6a4165c349f18e702257e6b5975411fc51bef859e253acef6a45d93f818e228329e80708cc1}
\pessHexLine{4e3554492b12f5866cb9e035c3321123e9f618c4ceedc3fc29b3b48f6e892b8453261a1b6faef1810e4cae9954fb11790d415ed1734d950e55ed39c7baf839a7851dde10c1dada793444c3539ee9938acc9a6b0d7dc50c125bb1c17a695ebcb0d07062887090b9cfe0f2a3f824ac48b403e3de419d81f8d798b74e8fac1a531c7229fd78b5619ca6da7a34647053a15a5329adeb446844469aa12513452e1815}
\pessHexLine{f129b02956560557bf27dc0ccba54e8c0370fbfcf33fde1c85387a9cc80e1f3173071a1bc95e87e00907d4bce24d4e33c0efea048fed3e2f18bacb9b9beb8be3b2ee6827189a14757b3af5cfad1e1a38fb716a861a9dd669fe963047bf4c1bc92a5bf08ce5d81d708cb9df8ffe9716a6a3f3485fa7fe8253c2a9056f077292963091e0e8445d6be5aca408eca6b5559ea8d15e52976285b519c2e9748f7aec78}
\pessHexLine{a19b064f0f2ee2caebb8b99710def5738997017768ad6ea43a64cefd7754302e22e7e01dd87a910b60d07149279c9b62d196f4067d35ad59d12adb9d3ccdc2816a54b4fcd1e1c49cfd69043e55329d10635a87fb29e32e230f3d1a13135e5b057d5dab5c200ffb6b4f4c5d143b7efc0d323ca0ddc1b89c8c8ab403f5142f02f4341b7252a7db29500469585f399fa092e661d4badc3034de7466091da0f374d4}
\pessHexLine{4c641cd9dd31335468c2eec17da039c37456bb63965f2fefcccaf435ab3e71dc9a58336e3bee335fce00b6d3754c37151bac2f46b56584667a9e4e9449ce43f7eece9b13938bf5ecf1f6696d7bafd3fa440b6585f98e2b91d2bb95592f21579048d1d4b2283895b02693b82f31f1d8ed85c0d674426ba0b1522f907a937265c22c6bc42f36bb44b880e5be082e5cfc166e21f2384047fa9b69ec9757e4ff70d1}
\pessHexLine{9d51831946801a538817ce7b991efd0e25257cc254139bc6e30712c28beef2979d18b390c4a54c63a2f2f7a692282e0f0a1bb63bdbe6f2cde6c3cfff4489116d2e66c8c9cb8a41ab68a10d756508075e584c6ab2203411294881fc5f7b6e3cededc47ee73dc90dfee93d2326fcb782af6c83e8da24534aea1ae3b52ebd900b04266227d5bd0d97f2049137fab041df178c52a7d07f84d8b09c60d42feedb962b}
\pessHexLine{c5d50054484a25c1c3d3fb7747412accf4457afbfe9d4318561bada549ff21dc9006bb1f1524d47ea9a9169ef36d19b8ba1ee15067f42d67c54cbda91b4df60cae77cbc347a22a1d5190359324efdf0d917831048c21b29f83f2a657a996b2b10eeab50fad777fd34dd19dd3c265d6ebd4d1af75c5dbc9790a912e5a0b7733d1cb5deff92e9a47f8df44ad1faedc85179e497d31c557ba0a8c0bc9898d645f13}
\pessHexLine{cec7c276231dde3c19e96834cf7a4938cc3b276b9c822bbf30d819d816867010b7111cba29989470e5c31b518e561e6f79bc70e8b8bc1e229c2e0dcb18c026e7056e7968ed781b84d75646acc564e9ace0139389d1f481987acba6dcc4420ac1b7dd0ab0464cebfb6e69ee96e0713f186849bdec2d27f10fb6985ebe3033ed80c57e43bd6564a493e580e838a03745ae9ba675734065fd5e767d8d58471719a2}
\pessHexLine{5e050c49a6665e33b217284bf536f574e9d99feec384a6c14d070851692b7dff52bde944aff4e856ef7eb6b81e480e3f25e55cbdccc6028e02b12bb6e01a93e1f212ffd94f8b7a9de9e69f547fb5478c60af4d9ab38ae5b56e5a89548d32d9fb4388d5883e469936663fcc9b4968d09e0caf4187ba1df528bf0d997296dde2c9ad4ebace52ddb08c98e7e8383aee3272aa732dc80d91aed67ac51d0c095f68ce}
\pessHexLine{bb3d685f19de6536ac3cd127f524fa24a76b7227e764723eb35fc1bc5424eb47e5d5268576d1c9c88361e72f47e24d2a1e717dac32bd3663be636b45302a812865b5d393f68b3cef7cdf9deb19f2caf74834fde1e4231ac65084d734aa5665c6104a751dae0ffffecfd0a4ffb78a1cd0a8fb36b08cfa1ae38d965ca44ffca7d2ff00504b0304140000000800000021004392df9668030000fc0a00002f000000}
\pessHexLine{757073747265616d2f504553532f44656e7365416c676f726974686d50726570726f63657373436f73742e6c65616ead56db6ed340107dcf57cca3dd4a51ec86aa149028a512420145189187aa44ae3d8d9dda5e6bbda197675ef800fe802feb9730b35edf12a74d1179b1bd3b73e6ccd9ddb34945b84a7090af2e93388038cd8554303df3bce17bcc0a3c491642c62a4a4f45a1faa24ec52a5371b6f8e267d7}
\pessHexLine{2875d4e0ed39dee6a2c00b300905062a16d96090f92916b91f605f89a9c45c8a008ba284113966bd71be241885b22867a7324ef1835f449398d3548442620a0bcc50fa0ac379ce0173e55f2608960713c024816378f8f9db062bf2e87504afc1e38f89f998d803a01fcde6e286c63c78f8f5075cf8ceb9361c97b3ddf2cc7aa8abcc88267f819510a5331223c34c71ed3d42b6eda1cb701a03e0c879e9d238cf}
\pessHexLine{ddc4a18a34bb09553a80e33770794761092a58f2571f9c999ff17c0b808623ff07424413e08e34ff598908abec4a24217deaf85720525cf84d8243194e27a11b30a579ad292dfa028919871e8e4d1333a2ee725eb30092e3e6a47e253e894e526b716b546ad040cdeac6ab391e2857114df7eb68060ad67a83a51eecf2ffc88a10cbb25aa793a6b0c16966f528defa8182cfbe1a523de230e7878c17112d47a5}
\pessHexLine{93ad5f4dbe6ebd5a32a3b45d330988c97844a22d611f9cd18b46c97ee56f7874dbae9bdf0879ad1b2e83530e66aae92a61aaf4e08ad1b48e28f776b960a5f0f5ae832c89339fcf1b9c7731aa76759acddbe5a206f4f27aeb545be1a0a56941cee1c3aa20bfd820e681c543a493919532678c6eb7e826779b3dd1e38ae838ee116f405b77452941a497f4e933ba34c7b17d10357102a945e8b3950213f2350cc1}
\pessHexLine{22db5a902751ef1d4f7c17ab93308c55fc0389810eb1d70da8b2997e13da664026ab84e9fa30166225031c1a4ec4a1808a1f4334e97a6b1704f08dda1092e980c515fa4dcbd4acb3cc8b39985f4b777d2cf5bee2dab5f34ff1ad5a491c9e46220eb642742c77f3d219d68b51f5da8f53b1aedab8ef7ab13b1a1fede0c5ffcf6bf1d9ebb71beef41f0cb8319747f42d4de69922b72d091cb6b7dd7bde6b1bf496}
\pessHexLine{7afb66f9c63b45b38acec86ddf576d930afc24307873daddd633f9eec3d8863d03c0bfa709950b2a09b9aecb1c2de790e9111a58dddbd5ee71f6d6f5a31dbee23fefc2ef78c55737c3daadd0ba92a31e272e6f86d98693bb8d93b73db5822ab642e94be6803af21a472fc5699dd41eb3c62cdce11fe65f504b030414000000080000002100d8fb380ddf0500001f1100002e000000757073747265616d2f5045}
\pessHexLine{53532f44656e7365416c676f726974686d52616e6b457865637574696f6e2e6c65616ecd574f6f1b4514bfefa77888cb2e34dba642add43488260e42222ea1ee21220aee7877ec5dba9ed9ecccc671abde10125754c4895bbf0377b8f743f493f07b33bbf6da71480342901cd633f3de9bf77eefef4c755a173228eb519127944f4b5d593a3a180ce29e54463e2a26baca6d36ddcbd5c1854c6a9b6b15049f9d}
\pessHexLine{c88b521b794a0da391893fb9bdf541f021edeb5a59999212b6ae44b15509f59c64cb4f33482491d85a14fc5b49632895894e73350982233d93d5961e6fd999a652a4bc4bb92141456e25c4b56229114552178265c6b49f093561529b492a2badc7811e536e213a9fc216be1852b42ae61065e7a504bfb13b8ebe82bea0a24a4e72834b48a8d4f3b25ab20a2a3915b972b4ededa35c896a4eceb6055f6d60f668}
\pessHexLine{4ecfba803d8b83addb41a0c4549a52247213c04f20a683b02ea5ea9041da26a64331bb4a964cd7652c8e17d75ce1e8a36c6e72607ba5807e7e0108369a71242a5809248c3f3daa00eb17c26487c0270852395eba638f010e47f480de7dff73e43ff46097f2318d6897b6196d457748164632dd166d4771a12777e963da0e029c6ab865296f28cfbae202c29f53e2eb5a285b43b73495e9c2fad8e8ba4a646f11}
\pessHexLine{1d7ce95dfa764dc111ab349a435aadc6ba486f24724514449812313cccc7861eee7c4ad5b8d86006930e0b67b12c8ad69c3063cb46f4eec7374e491c3164ebbaf2317301a175bdafd6c5e563a695c4eeefbf919eca89f03f47f32192441aca5eb8dbe1028074c7418b6383824127d98bd3762313e792b252cf16d40f9db661a353b450caff55333a01f5d0d44972bad86da430ed636163d4812113a1e2b06d0b}
\pessHexLine{b256cf254bc12c21f370980c0b0bbda3785a564ea7a0cb1628ad123d2d6b2b46009b0393cbc1935a51880ad5c27ef2587e232b4dea141e50d8554d90cc22272e7c2ee7d8fd1cf9a9e8dd0f3f81eb4dd489c2aedb1496cf698f540d6f4bb51aa8cba40cbf2afdd70bfde3172f3d5a6267ea91b1a4f04b5ea08c5e57af635437623d47046d3a1a2c83af317da86b0b44fe1b04c2167fbe3cdbac7114371aee36ce}
\pessHexLine{dc6c7a8cdafcc85a392dad13c3501a69e35ae5e7f1382fb85287635c55d12ed2303e47397f482340bca2dddf87bb05f2fd501fa15da28cfc9f61dff32a36a887c077af4e27d282e739850e9181145592f9edb8725d5914fba2ec88f94721bc806933a8e7a2ca5d2abf3c86814fd1df5fd109e0719dfef8944e7a32c953a63838e3f5cb54bb96ee304470d0f12b1e5fb6e8297abc4113a3a49962602c65685f9a}
\pessHexLine{bbbd44e753a69d5efc78805141b1b79b59469a98d0ef2f1718cec3b0871b7d8326af41d4faf2b8e3c79bd48963ae11c70edca0e3cff0268daa179bfc85c4c5ab0da5d9f681b2d268170cbd9827a02f6101ac889afde68336365c4e5f2b01351565d9c493cb44cd99a8397153307b5c8f445e45cb74e9e4d53f45316457f45c246dac2e504174eac7a6aac0ad0b526e2d3dd2d8d4e8786bada8727b730d5f4f73}
\pessHexLine{bb1299b95a3171510dfe251baf4ce5cdbebf697e43ee7a5d1b5efedf0c834f3f4ce9671cb5b9c52568ebb6e299d90973ef006b459241acd56e1ef705a4cd44d1960f2ac4cce5618bed442abc1e90d037457840876ea6ead3dbd70dc41ee06c80e51d748e01d7dbc36671c88b411fab81abbe7db7f633d160657e6ba438a9ccf9f63593b2524d16ad0e7beb5e0d51a5ca420e98322c50a00ef02853525956f923}
\pessHexLine{e81145ad938df79d83b0efd485cb180d5d4127beb77f2930b6efddbf7fffeef63d880a67798a119141387408fc1a41ab4ff86480b12eecb79bb7fdd54fa428627386a7244477aabe9fd266bcbe34ee3626f31d596f413bf2a109860d1d625f1b1b2fe217f3613157082b51acd5ab95707e5fd4ae09faf782d40bea8017e128bc062ecf84376433b73bf61d3fb6468498bbeacc332ec3dc1beac06d4318dc8853}
\pessHexLine{178d97c82bf99d7fc5c3bc759e0ec3557e580ac2ecfd17fc503ed1ea5cc25ab88eefaa51352bc690f3cb51f78993a236fc9cdfdea10adfc871e20990a326e476ced2503b3021658b2122ec964f9f236dc1c9a21865048dbb89a820902abdfe1dfe27504b030414000000080000002100da3348c1ca030000000a00002b000000757073747265616d2f504553532f44656e7365416c676f726974686d52616e6b}
\pessHexLine{4f7261636c652e6c65616eb556cd6edb4610bef329a6e8456c25bac9518983a69073698a18758018300466458ea485c95d6677294b0d720b0af41aa0e80be41d7a6fdfc44fd26f972bc996acba88d18b2dceecfc7ddf374bd6ba6c2b4e9a7652c98264dd68e3e8f4e4ec2c1bb1b2fcbc9a6923ddbcfe59a84b2eef3f7726eaa6e2932517ad935a25c9f717bc6cb4e531c558cb45e7391a7c957c4d2fa563232a}
\pessHexLine{526dcd4616a21a1894a2c6708927c796c44c48651d15a2712dcc0487cf208c649b24afe78cd35a4f07a5ae7192de2e44254bdfb07d4bd292e2051b9ab4b2723459919bc3a68d282acee827ae276cec5c36389968c52495e3993faf5b5512eabb8c7c098b8151db86f9c88909fe22915088685a4728da721fc7508093772d9b153a564a3b7246ce7c4a0640f81753f88452cdd00a4da41a74190b8d494d1be6cb}
\pessHexLine{92c151922851b36d44c187587915464912ddb03accdc5d9e1f640c380bb38dd6b0ae926401704343efcf6948af570d7ff381de478087f40284b0a3f30fd41be13196e8dca967761030e3e954169295dbd27964b8d00b0f4e6b1112f8007ff395f5dc431cc214f30d3d00a0e429c518ea5df20ae5cee9fad74f74fdf1734abd0eb6219d1a6e8417c728f3ddc063605d3f0ce955e36743bbc1427fffb1f51d2744}
\pessHexLine{12453250484f61b7f217f66d2938887a95d6976de343bd327f440b68238d12b86d2593a619d82c432462a7ad2247c7cf42013ac66f9f9794571a57d6aba04612d32797a6080a36efed403c598a02e06988f24ac2c3ef5a68dbade80afc05e4bc742a71b505f809c22313c461a944983c2c02975c065411aa0dd76b6473c353a9b06b5f8e7098784dd42880d145fab1a37d936217cb51b6ddd94dd8f018f2405a}
\pessHexLine{8bdb862e628afe6eae7e54df8d0ce30ebce79b1b232e57b79486615396a4b3c4015fc3b6c5dd20b0ef7804c21e55acc120aa11b7cbc4af66abdcae24df808753ef7e307487058a9fd71f7fbf57a7151672e1410b2bfd422eb97c19949bad051cdaf198df29e5745fcb9bbc112124ef2d32c89b97592d9a4eded2cb3b64c84ae1c4851c3f700710d2d5ebd3220bd8dbcd6af47c549fbec325b323e12d13b96e9d}
\pessHexLine{bf911f48486f9fe25bb24eb3475b65ef287e2dddc92a2f8445e4dce7df61eee99367b7b5bdadb451799f3af2fac830feb799bbd7d5ff3ef263bafeedf30db6c32410d8ec317d4b8f3673b76aaaab72bf4dbfcd0d2eb05c4efdefbffe8c1b7840b279603fce9653de8578ccb6503471ae7c7d95dd8cb9038ff8f61de2c303df145f02462f96dc5ba32e75bac5a9336415ab999befa3e40711a455b5a28b9833f7}
\pessHexLine{788ef16ef45f068758feaf6d2409abf29ecf867f00504b0304140000000800000021001c15aa8c480a0000ce1e000027000000757073747265616d2f504553532f44656e7365416c676f726974686d52616e6b65642e6c65616ea519cb6ee4c6f1ceafa82007918b11579a204120584e56995dc090633b5e23d04610889e999e21b3247b968f79686dc0809d607d0d90e414f8622009907b7276fe445f92aaae}
\pessHexLine{6eb2c9e168e50db00fb1bb5e5def2a656a5ea7d25bd5d334994192ad5451c1274f9f3f0f27322fe59374a98aa48ab38b241f02fa4d2df2aace3e11f3b99c3fddca595d252af7bc5f5ecbed4a95f2060c5229677cf3f8f847de8f8111406a0c314d2514227f09623693650995826992979ef7441f23207e4259af5669224b10390256b548612e676a2e0b3c99435295b02ad45ae608fd7b6617c267b144287c89}
\pessHexLine{87773339af0bfc2ec40661d54616c76a715c6d9466538e602dd2642e2ae451c5321b69ba15de95f4e212e45a163bafacb5948b3a85994ad3a444463015b3978854a87a19e3ffa2b2b291084909495ec9622166c85d21f95c559e28cb3a93201c2aaa1033d485a217ede83553314dd2a4dac1b21628472565e81d3ff6bc5c64b25c11b9015b7daa75e6796a85ba2867f8df1c2e92e5c72b59884a15255fb48868}
\pessHexLine{db21321f8acd214f68091c7280b528126dd7d75770069fed56f2d117703d9133d42f1e3f7d0557379e5756458d96449bb0cce0cf5526509c3378860e202bb80a6013cb427a0065722bf1e2eeeb3fe3076b97e1f8e6ee8f7f82abe626ca6446c06fbe846264a10bfc7e03cc0221935cbbc95a93a973f6980f9a434642b899ca56a9aca4a1b775a88cf0e7af3a1cce61eb9ac7daa2d5c7de0bbf007f829f46037c}
\pessHexLine{1da0f5b2a4ea6b0c45f6d03355818fa34747f2553413c51cd127a1d6c2b92110f2f1394c77f802941e1646590690d465453987459d93ecefc3ddb7ff9884f63123b03f6b751677dffe1389c50295132f5ca55d2456698b8627e92d6703ab427f7fff6f0a8302a30d4a88f511600ac058463ead317cc45b164f8a253cafa7157a4e88610971d0a5b135f86a5ad11b506e14372611498249d8186dabd1b7214613}
\pessHexLine{0640b5ebf06534cb476e2b26d1bc7246c4506bfa9a541a69e1c07ffaaa4ed6a15ab82f8f178176d36c25a02e937c89f89e27a6d342aeb5790d31f04b5517333949328c2c8a7bb6091a7d2e179c8408bc6c9d64123af87810d639b25f24296615f01beb15faadefb5f41ee444a98ce68d288d27dd7df31d0ccbd99878ba43ef2b319dc5b7ae079e78da4ea408b88e6f6ff8937cf00c3e92bf9368bd96105a20be}
\pessHexLine{65955ba3f4d5134d559dcf4bfbaaf0d46be46f75d5c6417bc64170de17bbd8c0750b342295b26d599f11de45694562b33c1f892acc929c82ad48967165e875f4c6a64bf2b9dc825f74422dd05259fb91c791882348ab482d22f32f465b98941f0ed226ed68f21c8ba6766a2e4c97387cbca24804ccb6e794dad01be9beeb1054d5305b2aac3a7e13e5ad40daf503906929b140e592995269bc943bf05fe23f67}
\pessHexLine{c88032c7ddd7df057d09f0ecedcc89c8db789fb4f6d50a8db4b186d5ca1ae7c4ee9abe31367ba1061b816b75d6f74dcbcb64ba7b6cd8d57fc33c4017eb2915cfba02b8a82330e2ec8960746d6518d678472a1d3693d01ac9a8d711acabf03db90ce20344cac4520e88d48b3803d6912868ab125f6b22460ccab96baf5f2c305f149ce7e3b53790e6f1efdaa47a9310b140b18c213ecb20710e2f8ef67d11f17c}
\pessHexLine{0791035f63164138d6c8855c24b91c225f74aaa4ebc3472853af684623f84564f31bd78656e98871634bc5fafe67a36de2edc39eddd155b148076a22d27212eee1371a471ad94833a18807ad898db792515179ba5d6631bb4e14c9ad6eee075cc838713f711f1393b7f9566092bc29eb6ef7736cdbc9d6ed826e5f4495c065a18bc8089ca711e2c82665d36ddd74b371821578dde6f8fffe753f2bfb57747c15}
\pessHexLine{707ef47b99641d9e06214e3873aee45baae4fb30e320ccc48a41761a04dd01dfff802adf4a6a53e97e66197c8156aa1fd3dd6f09911fdb0bee4eda5d5b73525fbc1939491331d736516ef0faef0e4912c734a39bc6381cbda7c81b15f4d0f0d5ba1c37d8638d3d7e38f6d8e253bbd2cdb6a67a1b6130144f39ac09b21c861c1bc831439a948257fe50930d6540c9a2df75f7be4b86b149a569b45a3d8fa05b6d}
\pessHexLine{e253126144944ad38c9924235fb979b2e42cd176e2f65ee0e0bd63eda07eba894337cd6dcbaeddf3b6ab0df4d55b5244403c8256e64e2674656c52a26638a6a5c1317c2a53319576e6c7793f5fd555d9ccdc224799566932c35070e67f1c962956317274c70eaf5f1c18475fdc802f3926bef90a5e04ed44d64d22b23f90daf6b21d4a133a74bb8124e8cea5c98104de2d2c49cff0894de6ddd11559b526d329}
\pessHexLine{deb5a13bbea20977ce78b6575bda5231585cfa58c9c38a8b0bc996fc552cf2251958d08a432d00ff60aa32f0260fc482b62450d479857d3028bdbc704d8a93473561d8d79528967abc7066ea183f0dad736000c7a816e31c62b8fbcb7f60c2a2d1ba4866ab6ad7ac96125a4755983e308dd38a896ff5b64a0f85561c3ef79b6d47b097905b87ba7bf3877b361c3c40d905c73907599a6427c34ec47790f4bd82}
\pessHexLine{0231a1d8ebc274cca44908ecb9354093157355fd1a4dcf4f2238ac31668107cd1ec8d9695c9b0959ef747072201e66ad47aa115545a486aace4bb880bcce7831458b3a2c65b9fe592f7ac860b486f27b75d414528c6a7d8bb5f389e5715f713ac8cd143a52992295292ec76ef10ad841267440be4b0eabea0adf894e2c4b59ac796bd82ad8ec09dd359ef6165b958d5a220387ddc5bb69883b4bc30cdf6fd54d}
\pessHexLine{b40ebfb8e9981accff5f8b4d72e18281e661bbd9276a17a5c2b3e65695c15abe112b949b940638b69f6deac1c622c6bf51937cf63a1c7afcba4535bb88f50d6a1d51d9964f699ddbee7731328d4131e6052c655e53b56eb7b3225394b4dcd5b32d438386755ff32ea665a7dc682c6e1ffd782a68c9f1fdbf867b27eb0d0ff6827023f546c3e7b68c26b5937d2b460c15ddca42d1b68236f1a8b0c642682345a9}
\pessHexLine{45ef82146c303de0e7e77a8940e1a4b54f8a57fa58f3c25ef07da7b938ec04ad1bf4eacfe688bc80fed1a06ff7055e4a52f19107fb522ba56d8a3028cf60738400ba31657f0e09986a2c1a64731496bb2cb3738f0a9cd2a7ade5130d2a312c66d0161a5d4430e356026b9c2e6e904b394715e6a811e367ba26d0ef21ccf8c4bbb0fb12c9bbbb5a7cc19b373c1cc3a3ce2c45dbc00b7240da109e602fdd50a3c3}
\pessHexLine{b939dc4fa917f49b9b4bcde56f047969202fe9435f9e350d96d9e06948cd6f4a8b7096ec195e5cea53ff81239e7e97459fd6736e107e8eefd26c35a99796dd2314c880624329cb58a544c26f7566001f7794b74704effdb1611134d1f893d3167dfcd39ff16af50727ecee5c647e1b72d2196b4c67c7636d77646d5dfad94ad1b8e29f58a1defb613ad54dd3253b3c2d2ee367eeee9696a5653d8d9049942c68}
\pessHexLine{bf49cda33fdd314094a9392d8d2b9623081a3a478cab730c528d02335a1dd819d3cf612e8fdc6dfd4ae8d1fe6dfbe37133f9ef97e09ba1b2e4d8ea9eb2c8b6c6879ad9a6b75668a61a94323864e51e0d9d08ae3bbf7fc009d2a514a6d2a41e8773cff616dc44b7090a8c648c5b139ff165672c1bdc890cd39cea5fa5b9a8eeb207d5d4803e63389b1a7544768e9ac8f33c8909afed34e9cbfc228d7e3cfc2bcf}
\pessHexLine{ff01504b0304140000000800000021008600b20d8c0a0000d52300002a000000757073747265616d2f504553532f44656e7365416c676f726974686d52656a656374696f6e2e6c65616ecd5a4f6fdbc815bff353bca287928e2cc7497a71e245b3898b1eda4d9004e8c15599113912a726390c87b4c5340b2c8a22c8f6d416e8b1b702bdf4b2a7def703ec87f027e97b334372445192edeca10a6089e4ccfb3f}
\pessHexLine{effdde633219d729f78a7a9e8a084456c8b2829767af5f4f9ff35cf1a7e95296a24ab2d72c2b52912fc756be2ce59ccd452a5425a26732af4a990ed6fd8655492ae6d3e7ac62d3af58357d2dde73cffbc5395f1552f119d8e58a479590b9e71d1dfec4fb293c8daa9aa510b1a2e03194fc0fe631449689f722e71097ec0a84824b968a9855b8902d99c855052c07a48f7445053c154b314f39b2a81e5b52b894}
\pessHexLine{362bbcacea32f7dee632e76fa7f016afcbe6d7ecea2dc99ff28ce79502068b92ab04e6b2ce63dcaaf8bb9ae71107b900554789a135853749ada04ab897a25c739e4a2d5dcc4b7189bb16a5cc8019bd54258b028ddaea33815c568006a9ead428a248071173967a752e16b2cc0e95f50414a5c8448544a7dee191e7e52ce3aa6028cf88fb5eb5a6f33c59f01c5424c9a25f8ae58b8297ac92a5320ffabd5f8a7c}
\pessHexLine{877b3d345524b3a2ae9831aaa57ec94aa1effcf187efe004de34053ff81ace7f29f20a7fc20fdfcd3c8f555529e675c5e13c9511da819cc5d09233789632a504de9b16a52c9ef3083d8ad43c0fed294b9e4186cf43fe2e5475067e811cd04b483500ff0c2f90e7f5c7bf034a5c0470e2017e8a296d81333885eb4f7f83d504c402af56e4a11c9f5e71b14c2abce6a9e2701f4e4e61dee04e859e0799a70d9c23}
\pessHexLine{0b4d6442cca61803283e058fb9c60843e567b805a31497a3aa186253143044b72e4b2817293e1464376413e2ef7913464c710509ca4cb23c79fc8561789ecc06ba92914d04de4a5f7f51e748f8f40bf8fe3fc82140f58fe1b0b746ab66c22e392495acd00d275b37df73cd78dc6d06a8f3854c63682d3430905e525ec1f9f5c7bf220563a990c5f14c3f413747fa07408874db05867d48ec8f038797dea22d7a}
\pessHexLine{dc5de34abe42ef7537769bb667a695e84442b2982e882c5f31924047d83c148b05898b01174cb3a2b486f2bc982ffa74f39cf2cf3edfe867fe8b42a72f5a7395f09223431b7f92e4c958856944c2151e592deb07a08c4496d8e219bb4ac98c9bdb3b83bb631722d99c2f0d576b5e63b651e6c6284684766b38646d8d1b252c5fd241bafef65f7ba5a18fc26c56a1a595bdfefebf1dbf756157fd0273a4ec634a}
\pessHexLine{05bd1a146e36dbe83328b5c927c3c334018a49279b98e028a9c469f79a9a63f2e63eeffab818ef5dfff91f639e3e3945d26d45017f3d6e0a380b88577fea0de370c1445a97fc56acb50afe9ae4489f2806adf18d4bc177934100bf074dc61a914ce8129918e95b9166ebd9714d9f0d3bcf36145375a121c12d14f357fa29fe48e8974d4a3751d737e149e9af4fed264f1b9d0acc56bcbce4aa976bc441679e0e}
\pessHexLine{3b93c31b484ca899b432d03f69669e13c4c96ac300081b581ab678243492aa5bd8c3e8bd42415cab689bf849a37f36fa6ea3537a77ec4efb8be6d6e6bbc9c2a64fd7360d6823ffd6ae198f7c8789398237ded204baaec6b50585f8c026af0ff09ea3a73075994cf181005aa45788a4cd554e0c3b3c675d1611b6606c8ff56445fe464451f1b02a6b4e77d0fd085e0f0181522c482e8459281cbfc4c340988f45}
\pessHexLine{112f34da99b4b8d6223b8b45191e7a1d3bc8b07d42045afc2a72045d083311f30d02cbaeb61105e75f21f3aca81a425d3789a88496dc8727e05b0c83042fa70b9156bc44cb4f2356c6ce611c0b20df224691f15f31954cad486d586f8b2e9bd99d72d115749da93e830925bc008e3a7ab04bbb2108ecd1843d61e6683b114121d0badf848b4154b62821d42517508109b5b677d0c4a1cadfa1183ee1588cbacf}
\pessHexLine{b67c13f4a6df6d9603d77c3f82c35d50e7a04003cdac7a3a189af560f8b1f80fdcdc7e7602f8f6d31681d0b9d7c7894dbfceb341bc34c378693fa65eecae11a15108b9af881546e5ba6c2d2fcd66506ffbbda644f5060f8d213aa4ee18c0c4c1ecb126eb04624471785f678f7f06bb338625aed50b331993a5b02e9e79bdc5096ec7e292e036929ee6fc671a6eeb1539f6ba8c7a58548abf9be89335f35c5557}
\pessHexLine{5b554523ad6c3a7e0ad8e71eea51419f81017b73145437f4d0089ec6ba71b7ae58728c16ea6434ad54aad1a46b41516888dcb688eb948b29ce1af2081e69dcdc23b31b633adae63fd4142cb16da0cec571c69b0b9df789c2688fd8f7701be0ae0fdccdeec0de97572146b0f95a54d77ffa86f8f91811ad632dfeb55e926993cb4cb0f4704e539b767c834b1e53112d1b503cb56320f4099e39564126a97d3bf2}
\pessHexLine{1f3e38f02fee1d0781f614c1f86e66f48c60c3458fd2f18b147c0407e0e3fd7bd86b4e9578cff1d7cf831eb3b9fb438a019788f18ddedc1afd60c3096b125c582b1fc1c307831e7c8e09848261b0fd51b7c36e4077638dcfebacdb89b6d5ddeca6a5c9cc855434251255b37666c7e2e591ad355a9411ab38cd3c32c9ea7446c627fe9d2c7af1c9c0289ad7839ecf1ae53eca0629c2a739618ab5135785e8f445}
\pessHexLine{bb2f98a6bc63a8cb2c8a42aad3975cd818d44630c6d9630643b5a758a7d556a2a53e715a4de3fd3d16b68eeb34df306acfd714f76d663ab8012d3dd7580b2de331f2168b63dbf3a23e785265d45fe27373949dd0b2ed4b36ad4a9663d46bb3980bac4e246d60ceec1b4c981617eb336986b12d82a5745ad42ac1a27c45c5402e80b2951d80523e5e4baa6b003b7437eecbac12efb84db7f1ce66ff30ed062e2d}
\pessHexLine{f4e9c782be3bafb0830d0d150c883cc54d7ba68683214a3742e95ca11279b54b2cdb9f6f1bc451955ea493cdc1c51ee8e24e1ff70fc9ec54a771057748135f912fb117b140026bf18064e3901c364ddd9e4e286a9bbcfdf33bdb5e3940c799379f77c3e2b377bae1596b7fcc4cc7cceffd58664c60bf9860f9c8918d51cd0456d7dce8b822bfae30403e81dd73fde9dffac6b776b7e761ad1ab65a22efe25973}
\pessHexLine{0c350cdac91651cd1c6fd967d77ff9681976813c82af7ca3ce1ad9c062ae537bdb5c1ddaa70e1eeb13368ad0cab29f7c47187ed729e2e4ef76126b1ca609cc6cd5204693960fc911aa98c6ab985a517792826ce08c8b8ce9cc31f82cd3edec10da7336aaab8d49dfdf61cc1e4f68fcd68e1ef5437a05e2c0af714142f36ac18994756dad5928d5bec4244eefc1588e4be8eb425934dbbd9cd287cdcc08741282}
\pessHexLine{a27d7b83c189c53ae5545a29c9608751a29fd7d2af11a207c8a101c877b3bf45b82a6329bd5b788025ccb5dc133744dbc5058b0df935233ed19bdde5ad6f3790f3ddbded7aca89bd3167b467e7d5a00b1a75fe10d6b88bb0f2aafe24ae95ff1dc6dad251694377d45e12b50d815a4907f6dc4211bd610d42508ceed159ed9291d6001192a6409609fab7603edeb72d9d86fcafda8eaeebe77af4c0d6def26adb}
\pessHexLine{1f52709b37bb09334d599432746a8ca07fa9f767d898b139b57bb871248a6db36330fbff5f00ef6923bc3b0c3bc6e3da5f6f40828db6b19b058cb6257439deeade4118a3e94020bb7433ed6c1e3d1be43a3283fe6ddd0ef83f00e8a8bdc5b39b8ddd8505b4679aa89186c787aa42ece2a45181e00415d539d40dd9be2fdd1e8ced1cea73c2d1969ded9138feeae40ed3daf178da37c11dd9343ed3d57fee5e5a}
\pessHexLine{ed806330dbbd293dbb6700df9d21c960981ee23fdfcec87697eac7803659b26062dfaaba4767023b2bcb7e14c0f358ffd9fd7f3cfe07504b0304140000000800000021000e35b8f35d0a00003e21000030000000757073747265616d2f504553532f44656e7365416c676f726974686d53616d706c65457865637574696f6e2e6c65616ecd59cd6ee4c611bef329ca086070d6233a12ec8bd672bc7f410c2ce2}
\pessHexLine{8577811c0693410fd923b6876cd2dda428796d2087c058df8200498ebe0448f204c93979133d49aaaa9b7f331c6912014174d895c8eaeaaaeaafbeaa2ee64552673228eb75a662507959980a5ebd78fd3a7a2eb5954fb2cbc2a82acddf885206c1670b795d16562ec12fb032ae54a183e0c393f7829fc08b6b19d7954c2051b6523aae4e8cd05bb0222f33a52fa14155b02e6a9da04c53982d089d80ad0a232e}
\pessHexLine{51fd9b548288ab5a64509ae2d2889cdf490b02e214f7d54e5f86da79a5005b0a63255446c9083eaf2cd8a236b10c14add928ad2a090ab72b25fea32ba8d00f2836508a846c288b469a936273523505906e1b01596165757225b25a26015ab2166b95a9ea061fe742572ab680fa0b9ddde026f81ef55d29d990de0a17c7224e25b9252a790eda290e6aadae24d95a18b72dee416a7294324a64ea1b5cb3be610d}
\pessHexLine{92e328d6996c031105271f068116b9448f63397544af29cad21d019f49814e1f3acbc9e718c4838bbe945fb9b39e7af952344120d66b23afe04b3aa1b08173b8fded1f66707e013f571ac233f83534b320c88a188f57698c8e463fde3e41c13737a5fc0e16cf65ac1272fac5d7f06409610231bec4d514a9273308aff14ffcff3c00fce9a421dc20445220f16bde50e98d349ffb2d9e580807b2d770fbee1dca}
\pessHexLine{debefb0bd0ef3f403c43b36c656a449e91f09a8e6de040934a23714707407cfa92d017b29be81020f6a42427287a2856188381c207fcfc024141a2161aaf210812b90142261efa30507ee7863cb8fdf1af8be51c229997d5cd1ccc26bbfdf16f6e2502f75718f367055af1d6affe0e42db2bc04819fccb5b3850fcaf3f9130ea473b338ce9950b9695a6ea54da88ed0e09b34f5545761bf232449350eb390a38}
\pessHexLine{3fe670159dce09b1a68185d3b22aeaaaacab3909b9382c1f7be349fc0c3e80530c36421cb33a2757563eacc779c2071f0e2360d1bae8d49b84d11e9948eee1eee30d99761eb4dd19eef3113cc2c87c0067b4c7fa06252d92272c06c2731f5ade710e6d405799d49755ba24ce3c8117c809379018d1406d25918a045de7c8089426b8e612c94d7abaa3971b752d93934625c8a4c47ac864551a01b20381c37096}
\pessHexLine{4ee163dde26cecf039bc8d45d94add7eff7b607668e10df4929e7e5172ee77cf1d94d0ed6fe1a77358c1c5a7106ab46f4e074c4f5774d6730c287a8ef6cf5082c339405e5614dbbabc1779f4a33690500ed3eb0889193e81f50cde7f1fde43101265a269b6c8259816671fb54b6566a5ffd5ed5d09953132c6b15ad3e1a2a59d6c48820471fe9f74769a39d649910b62b606d67d0e7bb6eae2e4e80f1f45c4ff}
\pessHexLine{d14665c8f6c858b546a862d07a6f7a94d279afe43556c2230e700ab10742151e1370cc263c2b1f84569123d8d07bdc90c236c7a2aaf03e9b59970bc4086eb37d469823456a0ca9b62b4f8dcb2e7b789fb98fecb28f883b2aafeb88a00c311d72c93fdfc7f5ac0b16beed2ac42b8365f82887675dbc2790449b6228bb487ee6647a038edb824e8073d039e1c38b0d4ded6a31bda2a68a53ee1b690ac614521efd}
\pessHexLine{6debd82d56699f7d2616c433ac8fdb31e27597a354629c109f06f7378bb16ff30138e7fe5896ed22ecf1aa95da58f8e4f1a7ac6225b2ccd1dc1b6e8b4aea77846e7b3ce4455b9d903dae279c8f3a356ca664a62e956fbdb00fca155ace54b7838b5d4a7f102aee3dd433b8fde1cfeccd236a6b5c1df878467c77ec0939b48f77583ef0cc527125216d7a627561b98b55294d77cb12880ab58c7456dc26a44376}
\pessHexLine{3c0890693024bd3cfda9f13220a87174e07856e8d8c8aa6d7b296a059645ee84d13ccc105863dbb8b5734481c4927a457709d1f6d97c25701780b60ad67aba047600e0c2b7dd2f7b1370d88eea5f07a6a902c815286c5bbb66b6570cd98dc9825852eb4c456960bab3771075bc2ac4298b22b37850d1cfb740a577508359c4775bad081b67fb5dbb9d55bc3d500ed9dc81b8df1f178cf7bfdb06961f193330c8}
\pessHexLine{8c0d6a8dd2f29a51b7d37bed48ba80932c95e9fd0df94ddb7412306c25cba775724915ba19a3c135c69369ddf67a1ff75cc6375a84682a2cde46b514c65d6791c909b5d8c1adf12d5218ea2b5b8c52978718ae91cd0b903a2ef8164c9ddc98d46a3dc16803637be08e596c0abc3d9ded016bc8665b7471101c179b6942db1ea4b37e8701976def65b24152ecb2597937f38c37a41fa73ea59884d3a9343b943a}
\pessHexLine{3d473d865a6f8a2c19460459f1d1e30171dd9555ce76d327953bcea98cf2f6b2b907f26f7657ae0da2912e8fb7fbee0474f60b9f7fbe8cec25df68eb9d77d376ec08ed5401771322cc486b377536a8067e08c45d47e62624566618adc1a409b0d555493bc3d949271ec5ac6c89cdd4bd4915f8deffdec41a35176e553a8dbbae19f4706993b2ebf75cedc5f75b9e4b74cf7f5924c816f4e8f6dd6ff0a86874d1}
\pessHexLine{dfbfbbf67e324b2fa59686c64a542ced5ed28ef24c7e8d8677758bec2495aee6456473a4f457d0a2c7d66ba2e361422efce28727fe81fce6b6649ce4e57f91e4ced8b41ce9f39940881de5c210e1e315032bcc64ee92ae23b377919a3ddd87737368d3feba9d131d8d2ec824e35178d7e98ef51403066615693929b7c1ed1c3efb0b0d03d7f08c0d57eedd17cf2f7634414b97966e039337a4093d3317e83d7e}
\pessHexLine{e2840cc737c7c1c18c8784b3c8dee439b6ca42d399ce267dd4dec7a13b2ef5f85804d496722ddd446793ebaf68fd3067433f1ac865be729381084f17d79fcef65450af7efbfdefe864e783c1d92ef31ab9c17684b3eba6c557119d2ee73cb68c3411ca0a2fe016773224962291a0c45974ca43ba9fadfa546c7f94ae90321069d5ee662e075833f9e0f5d28d81733cad0c4239a5f9c9ceca7ffeddb1398bdcfe}
\pessHexLine{f11f189c831264dc196f4f7aba160c6f0c080bac003c05a3464c17d05e1f634c67d78af9417f377d8f8549b0eed09d72af4c6074d09dff930a01ce1a7f7f6b9bb4b0e176763469e987adc100aadde4d9bbd5749583970958843ba5b13705192245731cbf6817f3e778433339f23cd6db78f4bdc3489ae853439ce3c55d10ad3ca62f2878d73792c69a89632cdf1cf307138e3df2605ce4a5ffd2c10dbaacbed8}
\pessHexLine{1bf22007edddbf6683673b33b799639622cad11b9eb45926db3de2707ebd2a10df8db2d2e74ecec3070d92fb118ac61cd672832001a1790ed17d0e8a4516d7193bbc87a5a959d5037bf83e38772388ef26af292243eabc638ab4bd6786f4bfe9e1e7bde50f6fe78329f2be23325cdf2edcea21a52fbaa0234dca654bf125d78bdd5e614164da2d581e7149b04759e5d64f14507790632b8eb799b823c50ba9ef}
\pessHexLine{04d60888156d35072a34bb95d35f475c46f1bce35926aca5ef14112645d97f635bcd96c7f649f63fe8922642bbd32b4d898e8ba5bb69705d711f874f18c699e8c84c6e362a56c4017ebc3426b603bc85e07c893af85b001ddcb61f2cf49f4b9f2a1db1d421e2f2cc85bcc56264daf817d6f5caa85cfe42d8943e29202fe5fcaa233fcf19aedcd059b187149c23e863f015c2b9b4925fafba2bd6be7b614abf6e}
\pessHexLine{b93c0dd11b51996d79cb07a75f7c31f50df9b9df256ab763b77633620be9b603bebf663afdfe23c28a879a1d0113525c1fd1a5d9d8a5a90d82009b88633eb1ff1b504b03041400000008000000210016c92c8f8b1100002443000029000000757073747265616d2f504553532f44656e7365416c676f726974686d53616d706c696e672e6c65616edd1ccb8e1bc7f1ceafe82007cf485c4a5ce460acbd4eb2f2}
\pessHexLine{0a3114cb42e4bd5860c643b26767cc797067862b52b201230e0c39a738408e817308100bc8c5bee4a2933f60fd0ffb25a9aa7ecf834b49eb20c842dee54c7757d7bbaaab9ace8af92ae583e56a9a26339664cba2acd983e3870f470fca24e3bf09abb86bf061982d53fe202ceb9c975563c6fb611da7c974f46e5887a3bb495ef17af4a0780c1379bd6deafdb01edd898ba2e2a3a3b04a6683c1af1ef1f5129e}
\pessHexLine{274c2eabf8ac4e8a7c30b8b5f7b3c1cfd9499e444599b10ad149f253f638a9e36255b3922fd370c6339ed783c1873167cbb29886d3244dea0dab9630c4928ad53010ceea5598b228c9939ab35991a6620b5644ece3c5c77b3c2528ac5a4d01fd6a00af7159922f619b799185493e0232cad3240fd38a8525ed75cee76cba315057790de80d5909f4f2122084f920acaa5506f34258652848f29a9711203862bf}
\pessHexLine{0b73d8606f9a203d9f48b466e112e6e77376b60af37a05b4f3b09cc503dcb8e2cb1076e02c2a8b0c36011205067b69f818d12e4a9e8d067bb706833cccb8e003c9f35d0e52fa757a5a94c0c0eca144663028963c67d50cfeccd95172fac19203fc02244e0366e9510232390fcb249ca69c3dbdf88e1db00f374b7ee333f6e85d3e4be6f8fef88c5d7c3781bd8b7c5664c03f9aac455a6440687336f063201117}
\pessHexLine{3ce241146649ba09000acf96204e4f48017614ba06cb7ce62de0f9f28f7f854f317e5cb0cbaffea1e4350bcbb9cf0e060c7eee37c08c965253efc024b68069872049981a87e79cc53907603d53471a965ac358f9983d9226a0100e92280a721ed0c390e1a7b3a1c4dd0109efc5a409812a327e1ac2a7625a23b997df7c5b0d595c5d7ef31cf703cc608caf419f71c81a857f83c19c47927fbf0555783d965910}
\pessHexLine{3ab80553525ebf8738f5084c6ebe60f10226bbce66b412268d7b04bbeb4406c6f4aa54114ddeb1bd8c5d7ef917f6a02c96beb5f983128ce0782299e0196e5af4f8238149b402b36187efb063568dcec3d46787b40ad6797dda132529983e3bf6092dc2fa6f3ebb65e33a9a917b84ad948655e0485991a71bf60850a1dd8728a051c9abba4c66359f8b6770a4606843a304c37ece0f0957e0460d264c1b07b382}
\pessHexLine{6b1da51736f6a89fa8e8975ffe59cdc9566900ee4d43c277f08c70820a3d7f9f0219d62511720fdd56cebcb1e2074f81fedb7e0bf0b428524e8890e3d2fa416edbd58f2859f3f9ab69491cc1a0587ff9a72fe5045c142dd480901e2e5ff82fa72b066e4b672c4cd89eb58faf34020870deefa83e2835cb845c110b8574241d087e4a540d3111fc5b4c0cdbc54601048ba408c0eed9539c462cfe4cb278ac7804}
\pessHexLine{8fb96679ae79e6e540d1d825706cd1951b6a0e95fcc440d365a3c7beadc6df56e3c257065901ca1d56a090555c3c66b769028c92b7f5359059134883974d6898cb4826400203d2ce35285c600d83a5308f70ca851e1e2253c8355ac66d2d00760665721ad71316d62cd6704b44d1c64be07a831894c3df3e8e76e18f60c3e532c5b8989c6324c23f10b98015a39cbf016cc53fa0c3cb12a6e6902e84983b1815}
\pessHexLine{c8783605ed797dcf1c2fc6b6ba3c5dc3d3c577a846f869cd2e9f3dd386f852f626962a5b7374c8b637579b320a6c9657913b3c5d7f46bb300f9889820bd9aac2842e5efbed778bb12fe51bb2472d63418ae3c5444dce7aecaa7e5c74d8d5fe2e76b5ef6ac17e8f5d29ff632993d29a5b04c9bc16bae577d9de7847db1bfff4b637dec9f8bc0a3f8c85dc1ac8ecf743108c9150e44327a49dec1a5460dff01119}
\pessHexLine{491bd07f62b37d49be4a0cc5d485b0253375d13115fd3e001de274b19dd9ab1c5fab23191bc0fb0878bb5f370a66829f56337a2fb7efd0609d744bb511db5db99f78a37c91786fb6671a843b83566e33a53e7eec136061fa960ec01806576d0a64c4c61886ac779665324389b49e0b3aa5ddc86cff2a9f8e4a0a1693d4c9399e930f588785c3967f87fc4b397ef0fb70fe84b42e9b4204a013ea9ec5505a891a}
\pessHexLine{b5e7c00255303e6d1926d71326f66def076162b3255078318e6e1aefd61b311148dcbc7a30814fff94a09b895c8f2375c28d9ee0267d6de72aa77b4fd743b6f9cce19a5874a8ed9e3cce23a06fa257a31a752fb6525bcba8e0345016ec098b9f680596faab527e9e05f8a9ac751a89af50f9e04058e4c2cf88d525682707d7fc842a36ac8c52f629fea6c11ffe2dcfb1f1baf1bc4b1826722812138926f40a64}
\pessHexLine{896bda2616fbca1f07d6495d5021735d34104d9026c61a147465269ed316c376ac460ded0eebda040248c4abb3151673fe6f8d0170d2aebd3be5f2d9ef95e6ca58657c84b5ad60e81ad4027e6f860cbd191c5626bdd9472babebcf43eca9ed2480122b837c43063d8e7fe1ba5f90b474bf977ff8bcc3f5deeec6bbcb2f08d16c83d0e56180c7da8d0bb2966581a3b789a06ea7b46823a06a64d6eeee89006b4f}
\pessHexLine{715283829cc8f283abd4041c615c3efb5aaacec9108fff528dc412aa038ce5f9df980e02c65046c8f46e40dbebc143a5c700ff393bf1dd3c9f7223983fec2c2f48e709900fd889aad990e6af2dcd27e878a8b0f7b19c295fd76c6dfce8a330c7124b96a94a0a6e306910a9fc420f8d22f371e8442b6a70151f367d2cb64cd5e279b3f6d2557b12fc02e34347e7300ef2e361a32834d186e01486f2d352860011}
\pessHexLine{6ad62cd86de286264e37810c2ac6c14932de7eeb1d6bd8f83a6b580548c8882146daa5ece756295b96c4d8c5f3c90eb54951720b22c21d0967de1280a1f3bc78eea3205ddf1e918ba6da23ec8a7f88eb42b24b59c113baf6e357a86c8e6451963f7ee537056ead636bbfaf6ea8aa836d41596151701f95b449a2b0eeadc4699d95a4b554b78b40a9ce6a31906772a90695260289a58e02205f7ab456d1d812d6}
\pessHexLine{64b7ea6a3733b4b1fe3778429ebc9b2f8eb95fc9a4b60368322e50ce51123864afc1b75b7b7b0c7b735152427ccc0aeab32510e2799960034d76b1b8ccfe56cd665f0a00d9dead662f80d0cb7898eb14eae45a0a4f5e8c704e9cc2eff6acc8165e65c96ecba9e044c4a2ee0a94a5a74a7567613a13383872df9aa7f514c0f48117210506d4156531fcd9eaa4cde161ad327ad5a8b26b846e62372676c76b218a}
\pessHexLine{00bc5a601d65de92557ed4a0fb909941d6c1298966b3825c773ee3ec145e8a1e6fcef91cf4a9e280d65c299a6a1527f99c2f39fccab1e7daa34e72e96b2bd4be5ba0bb5685126ea033bbeed62b9166df7c65fd933e60223a7eeccc24720b1740bf9e3afee91a0e1736fddb5ca1e751ee73086f28c739537d2560c79960e456fdc663da2aeb53ee5da66fc469167f4c6ac2cf287501b4e4101c7df1a059eb17ce}
\pessHexLine{f9b7cf7c4cb1d1b1a2c6b11d73ce8aa7e2fc7a43cf200f9f4dba5624350fea72c5cda03063202f9ccf8322c21e6fce4f451913e479265fb033df22489e92b1eb7da64ec35d27e0e6514fd222fec291142034bdc3c0c2d94e5b10bd7982b1678a9bca69c689fcdabe287127e6d34d15f37306d12ac9f04245054a9f8469f204dc485d9053d161a88e21aac5453a77bc471ca61145a1c0be7ae2e6031f99d04fe6}
\pessHexLine{e75dbc909628fd053dbf49fee2e205124e61edc0e4051f01e93022a74b2f75d099377c847f958b8045d2f811ae743a63e3e8858f6a270cb04c0d7ee42407422b2f5e60c1fd80ba68883b396c7d10d4752b8e775c7ad0f408cf3dc2cbc6d68857bb12b61b0013d8b62d90ae706f1f9c202ebd2109bc2959e53a04c08222dc583f033c3cd4fdf8953124d42ef1113574bb4cdcad2df9aafd1bdb535144ce42ed36}
\pessHexLine{897ee3095379c0b5aaad77f43cd1b8d91c96e60f6a3679ab2db92c2c31567812a55bec1702dba69a105d6f4b6de910a12c37e019faf2d9e73079d88489fed981d2730fc0f1f70dd13b2c135e578bc7f85c00e86ce43a2a755280c3b2747e43862cc5c2bade57d73ad823e3f20c32c484c936b85108d408c04f785934fdab011a0c1a21c0c8b9c80b64e9a0a51d5a034ca152018eb3515d8679a56c520b7a1a0a}
\pessHexLine{37b28360c7249da66c219d327e40cab5ab4cd430e7dd14e996ab2d0756afc6adaa211a54e2a2906889893479e23b26d024c4447255af6b42ed5200e4b6149670872338467910c4e55bc206467c534caa8b1a5299835ddcedcdab7974c8c616112f793f68a2d5c7bacbd308a093a6d802597340335e8e1e730afe8053172bb79c118c8d4a356fd969831d7a92b22934a7bca883b4165c9e74ce486b91a9d4c129}
\pessHexLine{377302c5384581ccd84c1993f204715b74db7d53919387981551d917f200866f287453b7c34e08a8dd0f537a4f1e94473829c44f7d06b1730fef4dbbc67df581a22f93d82db5dffde0a2e0ba076aa57042d53a33b081dd4eba78613fb6ca079ad1cda43a3ee95b2733307725b5294e8402bd0f6eba2ef26446c28fd40d617e8e9a63f04c78e5680465c6e4e2dd0cf298dd3539a4b8b0e8c556543da6aa0e9696}
\pessHexLine{44b636b0dcecb19de3ddd5cc9ba5f09c8079c3e7551e415ecb94e768380ecd6927080d9c586b9d6d00ad63f1d2582304bd18518c299ac27b331faba177c9b599f22c4e8fdcf2ecf77d378dbf9f88ce03b85dc0f71cb2f7f7f0ce76e5d659bff7bb1b6df665508a2f52fd54c1bfe3163c5ef0d5fd4116697322b9df29d234a9b03dced7330eac9c853968023de19902ab142b3ccda152c83be7153092b9409329}
\pessHexLine{6e646b860087d1e915092595703b3aaac103671f7091916fae347aad4d349d6ea9000b021a6f3915c61a5cd46d931ffeb53343d9daf4e192fc13a0e6210494f7f24f3ec039dee5975fb7f6c51982d846371bcfec7412c706e240c51b24319417aad54e6b14162cf7acceb6a002420d9e4a47227194ae07a75b79d6e537df6e867d6b37fe683c14bc88a9a6832161546db2cc1f225ef4112f7137fafe0d322d21}
\pessHexLine{758acfbd936e8577baeb4973312e26c448e4ec64d00adb3415544d16751479aa6d4e3054639c365724cbaba4f2f668c00223c30a2229b1b6e3ea29661df6b3e2aa6729934f2ef190bd844582938bc31cd1bb4a9d6f7673f9d03118ccaa898a81baa4ef36eecc26013febb5caaea69e276f69a8fe5cab50281a2ffd54e88ea70aad5d5c1273e6f73514636bb291d9dd20556dd7665bd4ea79f662a6317a2584fa}
\pessHexLine{3ba91d37524071862d4486bb6dac2e54b52c5726c178ac2a57b3ba28d54d95527816b0786c260660c1b9b05dc71b50a3510fb496f5af417db06758cd620c33ea9b3bb2f8cd13faba11e432c4861c3839d381a82859b58a22484520d600d7b230dfc86f13516c5d2aaed8e16655f1089b8322e771f2d21da2cdc06a776cfb9e49234bdd2d23bdd2987f925cf5f2d91776451aebcc5fd825e9a1ba4243b56a5174}
\pessHexLine{8ef042cde5b36fbbf2dd97a542626d4ec05d7a0d47942a99eb67cb9c2871560c51f6cd212be58a0f3dc71009609bef51c9afe0736f24a0d3b0ac43fcd2b4fc75caab134a480aabc6f535d90570eeabd961d6feee0206db6a04342c795963d0b55d99eba35dfed066a27882fbcbbb6bfdfe23d03616146520cd2898162b38193420d379309eb14f59bcb4cf141f94a324878d6703e91de0406ad76d2ac92fafe3}
\pessHexLine{9ed1d237ad55b0e955352b9365fd468509262f31b3575e74ba9a9f821012f419dcf93aa430f33d398f4e275bdc00366a0399d75eab1b3862f7dc82f83d5954ba87ab8eacafe2d9b79410ce915a81e7a37bed0b4d7d49ae40492d960cc21afc0d76d4f238f7fe979c888d1756c8b09a7c24bde4ebfb046174f74e0c37af3e0ac8eb2b22d2c777fb5576cb19c64eda040e2753718b7cb7dd3bafe6194b32387464}
\pessHexLine{9fa96e41792f955cca12ea964b7cf87dcd7b821fb80be8f5892ac49e4c0d8823d34d39a23553b3263e325239d25211d334340fc029c047d6f5c5375b8174d1aae0e2171b0e1a6a2566de10db60a533a52f40589dbf94473561e4e93be8aa74ed5bc00535645d0a3f80637938cf828edf9745b8547b459e60f1b555d19d58f459c9c3b68b9edebecb02ab596580c996db75e51d169f6571b951b29e9ad2b22588}
\pessHexLine{edec3e69b37be1a89f9547e5adae8e6e60b6e4edb891ebca569a8a16776c7b747d5c764ad5ec7a763ab27b0e8c59d7795b3df097145be0fb42c74729d73b88fe04b5b83bb72270eefd5f1f1d10f90887fe3ef11eba6225c658d2727b99db9111748354c9408b320b20eff0adb4b2ff0811b56f77a3f5bd4c72a8f3233c0c2673bbac62faf4d2e3409ec4f339fddafa7f41f80f504b0304140000000800000021}
\pessHexLine{001f01ba06e3080000c21d000025000000757073747265616d2f504553532f44656e7365416c676f726974686d546170652e6c65616ecd59cd8ee3c611bef3292ac8854428ad7d8db38635de592440602fb21be430108416d514db22d99c6e7234dab5011fecc0b90501129f025f72489e2039276f324f92aaee26d9fcd1acd6318ccc6267a86675fdd757d5ad42ee9a9c0755b3cd4502a2a8a4aae1c5f5cb97}
\pessHexLine{cb67bcd47c95efa51275563c97eac8d4eeed84af94e041f0d10dbfafa4e66b701b344f6a21cb2078b2f849f053782e4a517350acdcc9026a56710da95450671c5852372c87845515df816645957315042b4306420383d46e2fb9ae91a452684452834c41943b5e71fc55d6b82c0a518b3b0e3bc58e7a09af321e28fe99d504496bae2ac5f137e85a56c8b736f253a1740d3c177bb1cd39202b758a013505516b}
\pessHexLine{e0f7a81fe4ec18a02646dd5c71b63b911677a88c53bb9783a44bf8443a5b179aa3a28a25b931a5d17cb70c164f82a06405d7154bf8ac53d1f220906819e84412ff2bb1ffb4e28ad55269fba2df7625ca3926bf66c7b9e5dfb49a8ed98c636f5fbd5072cbb62217ba16c9c7129d23738ab7e2180372d81a763c05d218c215fc1c5e9d2a1ee1df87affe0c0fbfff93f91c007c0eefc1d30fe1b71848f3a9849fc1}
\pessHexLine{fbb4b282ff7c6bb7af00f34594ba6625ba85a28f69539f868c6fdab5d51ac2d2ca21711d69cb0a179fc2f684c230491a1b9b128e68a091ff9a2b49e26d7c459972f52b277aa5216cd991be91d9a09b24410622bb605738302a8a46663de389d831f4ddf5edc0347f7d64de60cb0f63a2cff2ddcc1ce93f32b59465228baaa989a2070256d74a6c1b2ce39b5c2658f0ad4bd6f071ceb416b8b6c4a2aa3aee4170}
\pessHexLine{c794305cdeace0caf9e98b410a74cf57eb89ff069fafd65850880fe3555423c0b2968a1754ba1b7ebb91e9e6c8c53ec3ea0f2bb845b9544a571184193e574bfb129ec2ad7ba40055f4b98b47c234225cd53ddd764f141a9562094d852284a2b3e6643e7cf3651aa36447911ad9ed87a9f48c210866c779653b2a80b429f97d0d5bf3c16ecae8750621be827b4a0191d25fd812f69558b13cd71cde8bcc168d6d}
\pessHexLine{81c10d6aea945923c089728f6c1ef7c1b175c293c502ae5d92f548aef0a916269d11e309747b6c77ad80207e0908a4043e5453e42ef49cf5db8a7cd2970fc19079dfa5690f4855a3ecde68084b5b5488d62beb0b466b05ab0c692bafa21234af157626a208596c9e232a8436c244ee82bb31e5e5ebd96b19a694e156c3d0e861357ff8eaaf688e71b827d951445e4e1812e8d3a4577ca0f1e075ab78eaabdea5}
\pessHexLine{883ac28ddb1a1b8f3833d6810d3ec8323fc1cd7cf359a2bb3afa99da9b56a85f8bce5f8824c5d05f7e6d90c756c649576357cd78e176b0b4b56633d8a2c1adef66486618b5bb5a3779aee86b21a69684dd7f59343986bd583b7fba555c31c6d1328e10b877f0a2dc2b532104edd8725195cd6584cc102aac425b5d3804418e15a3ec8845438899ab725eeeebec03684a9a49ecc884097ec2012ce528648bf3ca}
\pessHexLine{bec450ecba32b3330e84d79dd77138a8fcbef502c9e17a8defdfb8b4fec2ce00aeeecc874f2b53d92b5b83316cc8a5d834ec94b0a1b48efb6c7418748d861904d2b2c019ccc29053e8da50066d8ef9dd61946f5e7ed9bd1b2d1b1cf42e30a937c814535faaa5c5c290110b87d79d6286f4a9539a4089ecb8a869f7dd62d8935da22afbdef0a7bdf0f0dddfefadcb1ebefb8723da9e368ecdbd117defd6fffd4f}
\pessHexLine{87f66406a1bbd1c9c66549ba2e45f91984db538bf0d69e18f974081f395ee08604e4f5f0977f21452fc34d0f990599b7b1eb2273c772743d0efa5e43eccbffad91b2d1206468136d82a29d8467ca60e2b58fa2f3051f9ecb414a5c0f0a9c5f09a4265290b7eb207e537994b1d7acfba63ea77fd7e6c37715114de7826e32906db6216e0d846eaa4667a93d27ac1d9187825687b86da271db655bd247718c7e7c}
\pessHexLine{2c33bc2bc4b08d4835fce2830f8da4a04fbde9d8b6c17f76c840c5311a317cef1635800c3c19ce37f2b0cdb568d2d1cf66a161f76ecd5cda29a44e327c7490617f3e37c134bddee3db37fbd4a3742960f3da41d325cd8c50d5444b1a93626825b9a7df19ef8f6603b6db6db003c67eb4696d87074a3c0fc4e8963f8e3a650cf480470299ac27bdccce7f0b7b37e01de933e6ceea289426c6f63a014ffa15210c}
\pessHexLine{264977746725cb4faf5d671b35847c34475ed01abc739af1f2fc98d8f604ec684e397b1237c8505ed41406d5333e370c2a27f50af782d49f147037f451e16eda1cb0260cc86f7c53ce64440c8f27d2fa5c93fba10d8d27a3786b4b92b172cf6914f1ea670667a795eac99fe0433ce9659d3c8377ef0fd1964dda36b31343df52adcfbbfec97cd71288ea4e424b6ce3e9efc0f2d9a40cf17fdd6102694f757881}
\pessHexLine{0745e66da3235c7f48bff90421a8a8ea13e2665fb058d80b744343c5882c448a077d93df548b1a08b55cad6e73991ca0c2626649c22bbaea53ac3c74f3a7bd1a7cc9110c77b260a2b4d73e74c346854ad36d775ff2e630993fdbd31fd24570f047d1b0e33298490d343e7cf3f5602e354af6b3a9f345d8ebe654236d0cd1929a208518934c6aecc0dd26e840214c9134ebb61abac8fa2322effbe771d454d5f8}
\pessHexLine{eca8aca357e8e6db06cfce02c7fc3136c676422c251ea3b9e6394aa460345bb4992cc11c7dcdede5a66da8aeb1dbab4c0f223b232d4a9e0bc2e17138ec1fdc05a328f82f99ce964d295072e180d786299a776d7f626b75f5dc7e9801d3c3ff1d987666c5e00d520e070f3f320ec6fe79bb032996275daa1a68fc7e215c0ef475993fb835d92b79f423f8483945febd9737b14e51d54356733ef4e82cba6accd3}
\pessHexLine{b38286e3953f60590cf6c297e918c8825180cf21b337844d11c1fed8599fec3326add47e44e01c5819eff513bf3bc23d8e18be0ba76cfd31e8d1e0ce6316857cc4d41efa2ebc291ad40539d699642e9fc867d6d5ddb971989fff1bd40c13741676a2e9383e495e394c518f2b9e80df09439c553310171ec60786712d902091d9f17a74733768dfd43d9e37b9ed1a8b9cdff11cf31fa76c5ed055acbb7fa57430}
\pessHexLine{f74428dfdec7ba6f85ea93f9a66c47d62c500ebd91a93ed33610be68ee1765525fd03ec28c1eb153ffe16fcef665827ef871faca4c909e39d597ad0dc471d077b2c3e0ea74d02f3b981f7861b41de7265eeee8ffd9af05ff0b504b030414000000080000002100fdc126b2cc060000dc15000025000000757073747265616d2f504553532f44656e7365416c676f726974686d547269652e6c65616eb558cb6e}
\pessHexLine{db4614ddf32b6e5020a06299a98dac9c38681e0e50c08ba20ed085a10a7c8cc469f8906786961d785914c9b640d11f28d04fe8befd137f49ef9d190e8714a5a8412a2d44cde3de739f7386659d35050b564d52f01478b9aa8582efce2e2ea2577553295e2dcfaab4cef0776ccd6b5649f6a258d682abbcfc3eaedeb12c08beb96437ab5ab219d82d92a58ad755103c3e7c107c0517ab58480609af62710b19d7}
\pessHexLine{93b1e04cc2a21620e37255b00c048a9341f0463099574c4ae01214930aa71a89802006692429dc0bf50216fc8665876b9ea9bc95ae8544f03667815e55b16b26202e8a3a8d5118a89cc12ace32ab0f9a8ae302c92238afeb77cd0ae22a038e560a0289f870e73aa82b82af70a7caa78325284c42aca0aca5025a58d519ea40adb41ad0319cd645c1e1e320a8e292a111291bf3e75b041c04f58a555b2212f02a}
\pessHexLine{6bd07bd70c682dac732658007007ac5ca95bfd54b078a11f12b42fcd212cd84281e0cb5cc189de36c1e98c097e4d3e7dcd529ec549c1ceae8220630b48735e647625dcfff22bbcaceb423f68782439b2a20b105348e0f439f005fea26b2b10c00a8c50a117cea730a7e9c8c033f2eb4ac5e83d5fc53947d7393df460f4902d53b89c910c251ad60a35238b1835e92145304e4e209134ee3484c61605c904a78c}
\pessHexLine{7a1337089d33f0b7afde9969b4449d439d0afc4b9fceead6234ea3c63681b055d78e9315046662456867b9ddc3d5560a2e1f4830b650a2f5fc78fff36fc671dadf84feebce91f4f768183f3d08075654e19e4410a061b560a573e7dc080d13e9bb8cfce71c6ef5928f0c7638398584f2d2262e960b4eae31d935908a1704402c4cbc518e448fe20a9ed3b8c4d613c3652b7e6a727366bb01cf47306e8697f05e}
\pessHexLine{0d2087798141a360a267aa2556e929aeb1cf68910e4e974656a8d281b822e3c28cca8669e1b475027777dd06a547464d5fb28a89b8e0efc9025a377486cd8b3cc61acfaf10a3d687a988e2c8020b72ceaee6ef99a8e77cb188ca15904191bc2d4bbb5f368924f1ed5ff4245c1a3ba60ee86ccceb76471a4b263d7cf47101d3e2b0e5915637a7e5a4907a05d259520cbc9dba67ed261b6a13584f6a872481674f}
\pessHexLine{9fdbe7543f8fdb6493644ac6ccf19b17332f4d684ab06a6e92bcd704ecd0a0f40e86e3a680ef3ffe6127948bb3c1a63c6c16895ee8a1309037316c5696f6825dd74b425fff81e7d8032ce67df26e58817d5f5ac0db93c3c43425550397aa5efa24f6dfdf7fd92d9cb6f08d3ee9a2ad71d45571db812157447a19e53cb91f63abd85c0f59acd35e6910e6991359976c197f1287e9aa3b60904aa37c4f8dc87d0e}
\pessHexLine{8986c0ba16ef301869d164967fa48d408fa9434d1488e16846413396c4185482c55904c81aa8d7179a9dfc80717b453c63e7e109fffcee8e02d59e96a1d79e2e6753389a6c1e9dd684822161200f0d940ece53b33814d1d11444748cc9773ce9b2dcec9dd78d5a356a779a2347e92bd2491e1d519fe840d3b6cf48ed4f1c2e7dcd5e6f74a78c6ff686793ab89f63dc311a770c8fbe40edee3270d33e9ecf9efa}
\pessHexLine{197a162311e8c8accc63a4dfc88a55dda4399264431570885294546011a44a9aeaa09495ac40b68f2b89edba743512bbccd94db7fc84b5d96ab99fcdd2edd4cb559d4bdaa1ea21f5723bc26daccdcbe8273e51db5f97236e9bca50f80093a76b7846ec573d03145df57867c6174d2dff48f68f0e2fcddab6996f1e7cfbd4cca84954334ffed79ad9c3b07ca6676d0951aed33df225c79a08d7081df3184dc2ec}
\pessHexLine{8037bc82f0187e84f5a49ff68898d1958ee95d6b0cff755c746e6ae5cdad91bbc5864e3d0a9a740c0b379da28d9da2561cb2a2115dbcfa89999b65a70e7535957669f46d37dde9f339ae1235decf1320379b33f65ad383ba5a8a1762d9bfd0bee64b144056374cef88572b6c276859c46e884298e66c4ee056dfd4b7c56c258217475c9eab2d93899e6c7b797e6d02562fe8cd85ec59aaa313f67c3b7619ecee}
\pessHexLine{d9825a92d017cef6d2d1cac540d08dad179891bbca268c50c85128a3911f5c527629c774682f2c02ee3f7cd04b36eb46c82dc4d0ca9e0eee821e45bc819b3e4514ebb16dd65373fd0d2defef426c537436318dc3bfbb8c24ea1aee9e47c809f10a84e1bf421656965eb7b1da5b9ebd87937b7cbbef4f22dcc2b59d47240e7bcfe7397148af05edd9a4d7ddf9321f8534c8afceed436fea9b5ab0c16c1d9e6d4c}
\pessHexLine{b62a888d922d9a299c2305c6960a0bf77e8ea8eb09567dd5944cf014e750f5d252da55d148fd3accbcb33bd46fe3ae1a266e1d49d0920804b93371f1f14e86917e673ba87e8765539a1a093c2356faf0213cf028e3b612748ae7ec264e555ffd7faec1ce0c12338892f06baf058a35f82750257eec55a2c913276ebad12a30bb19d2b06daf0eff05504b030414000000080000002100f82ce37a670b0000a224}
\pessHexLine{00001b000000757073747265616d2f504553532f44656e736542696e2e6c65616ead5a4b6f1cc711becfafa82007ef4abb433dec409025235e8764821523c2ab0b416c963d33bd3b1dcf4bf3204519066cc130925b12e8ea5b804040eed14127ff00fe08fe925475f74c4fcfcc2e25250664727abaabbe7a57f5304e832ae28e93555e247c107196e6251cb1328c84e77e196db89733f7691ef0dc9d89cdd38c}
\pessHexLine{e7ac4cf3c2fd5a241bf74024052fb71c9eb142f8eed79c45ead72ddb9e31bfc47d4f44c2725186bb771d081e050b7cb77bdb715a88529c8bf272f73e12c2717e7bca5f6469c197a037171cdfa689e3ec4d7fe5fc1a9e851cb23cf598272251e039f0d39c43ba8612df041c7530e52f7c5e1410f138668ef32c1405ac4524cf9df3426ebce06213963c8032af129f110760f9a68a795282486051f2ac807bd3e9}
\pessHexLine{7d24ed3c214af01971393bde5f2c568b674fbf5aedbfc85812f0c02df98b3317fe50167832abf0074344c4652df2a204dc4452a449e0c429312880b8c1ad3fa722296fe1ae4494844ec47c3a8d98c7232362790945c67c4ef42148117e92960e2b0a848aec029e71fc5fe24b157888bc102fb964a9b4e092023828c6a89f5c9c4b692778b8e41b9e6bbe74142116a80f5fbd7f5eb1a4ac6284ce723f9c38fc05}
\pessHexLine{da09aa2467c93768aa89641293cb3224c2820017a5e405cf183a262242036e24b7c2853fa6e0474cc40ee264c82ace228e7b58b449c9d56258a779cc22f15219036d16b3808377899aa407191bae33dd739c84c55c2a05c818eeefc8e833812e92a232a0f0f14700ed00c12369422cab927911373e758e6e2e57bebd7a030fe1d965c66f7d07a7184a25fe0a576f96e47753f8d218c9d825621713c87996f302}
\pessHexLine{758b2c112bf24938c97ccef1158bb4a3a1fc085c29b742153d611730322cc7164bb80879ce1dd0677113eebcfee91f70fde3cfcdea4a71c297d77ff91ec404eec0f55fff591f11661f3a8adcf477da54bf86c770b7ad47c4e338015fa3d364a81b18657886405ebd19c3686d411813b91f7f86878f6baa99dbd0456f46e69214aaa5cc854f8ad94d6eb46f168ef3346b31f02e5110749b0253168bf077e58499}
\pessHexLine{5be35c570949f3058835ece36f18750941001e151cee8c1594180974406ce799b96de4c460450cee8e61df71903ea69b58eba9368245fa5b5bbeef6014aebb664284c811e501bdd048b46ec456a2aaaceea2151b664a66092aae2283c1b53d03391067311ef760c76992f6406f7ab00d6ad228c1dc18dc2dc496009bed02445c7a6357005ca61fe95a23c7857549ec4982be547d7130f7f45c6cd3f5591bb471}
\pessHexLine{1c12edb612ec715ba8db43221558bae0542d4f2478e43d69cb88cfab4090ff78cb1e5099603b507de579c308a58e7c42e66fc170fdd3dfdaec11928947d2761f04a1de09a41fefdb74e7ab7857f86e0d39b10d56032504084d2bb028525ffd8a19ba8dd784e1ff146712fc50bcd791d70a774a22436987655974d9c8a7e1e03a26ed3c95d9b6c8b026acc4ba80479f7f21c55eb12832c2500a1a1463173299b7}
\pessHexLine{0ca21a454f31169204ebe82aa96255b9be62951f5e4ea70b3fbc60f94baab2b23591a465296e898fa53d4863a8aba22c5a03d6289e63887e78525786e8ea7b0c7f827b760a310e3692de851bc6d2bd3afa685b483a5a9aa07e4e0dfd0934a18a3b978d0a5b01236559e9d0913f310fa9455cc013bffca7d62daca4042aaddd9479914493af65d21aa034ec3370daa1b7bcf96c12e98ebd7718846e618e58fe4d}
\pessHexLine{7afe09f5a81c5b3bd9c1086a43a9ef429760d8a89ea7222820c066bda01e4cf65ed4c9a246c3340a2c7f6856a5e2a47bf79cc2b39d423940e875a3d4931a9bd98970662c6efc61068fd46ecb5fbc418f0819f66061463db661485447d82b6842aa5f18ddad59ebaea146d5d06dc717e0d2ca6705b6e254213525f902ad445664701a2ea12aa8210edd886f7da7ce29a0aaf5681768855dfb36d3cedd4de2cab5}
\pessHexLine{27adf06ca83b0e8e06aab54307906340a27b6c0cbd4d9a06b2ebd70675e1f7d875c2d9d5bb33d97c7396e81162828b6fe5226e7572eacfe16cb1777c862f66f53acd1e53397bf85599aed76a3c389b37eff550a6deba128d1c8fa67a34516771481275ff2f030d65be20dfbca4615351529e0c514ad34dcb2349a215c290cea8938ded8d27dd2475f50eaedea209e7da01b487e23225e14770f58e9a28dca21f}
\pessHexLine{dfd2e34c3fcdeaedf33b4dce9ed306a236978f48680f3ebdc1f1c393eefa4953b64235423e34ce7e82c51661e9d76aae6cbf6f25cf93267912d17be8fa8887b2ed1e49525320bd3f6c07136da63841b1f7e0febd3a20e5e383766532ac3cdd1fce508e7f69d925f7a1c0c4b90ff6af5ffd601708dada8d73b3f9d58ecdc808b7cff5e6c31d3bb7c06c62d063010d78521daad6104c6948a58b5642509564d46a}
\pessHexLine{60c57abdca29f55ebffa1ec2d9d88d33b913a5f6e52f56526b48db692c738713ab47d962a6c9acba36a293d292cd86c72ad5191b1270c8e98ea59656f98ef1dd8e83e82399b9be69a9c92fbaa392ee0a4ea4601d8d06da85e00637ed29479f423fed7a6f4738b9d1d8a216ce9874a428d75591188c1b15b4e17a692503ca6e544ef489ba5719e9c8960bc6295aa6de79be91ebc334425696cab7fce026dd3456}
\pessHexLine{6839471f3f6663ccb02bd5b0279cdaa04d0998fb969fdb6e83c46480f4a46b65bc964a54bb34d27dd6738a8dd1400b0b61ada291e574630a236318e3bc31b54a43385e0de3689966db9981d96b3e6e9130616f15eae65dbb47e8f509264ba9ff4c3f40fc27d0ef1876ef9adf6999736e750f6aba9b5b4e62f411ce1b25fae939cf295fbeeb8f42daa6b707b5d55b3d6ca929bf80531a4b55ed5acab52a596346}
\pessHexLine{a35adc3a67ed6ed0cb89babbb27476297fb8398b58bee1fd0e4d899ea454557ff977ab26a004b88a6e8a1e97ebe34ed792517ad133a665a41f26a04c7538d1342692db449ed5e66bc5ff08c3822e0dccf587ac21b22da0022a79e942857a6f5a8386edfb70b5658f482b96dc1157fc4b19f31f2479479d4d51eda933bd68a4de0d3be20ab59260d965256d6ab1e9a0ff18461bbe6ca222e725c321295081b1d7}
\pessHexLine{4ca7430e0ff5e0d59ca62e7447753cb43616cfa9d2282eade23290d0751938dc526c7a24ba70eb4c6f2aaa9591ed9cbb35431fca749c1b1d5939e63d4b999441ebe9c642d63ad3401fbc34545153d7fd4eb93f1c9bc2816a23db3ede71f758db06ab9f4ac63a5db2c4e75474b0b86289dd0597aec45aaf07edb7b5e03a2a2b6a7e4b60650dbb8172f54eba8e9a51ea228e1645231221fc417b9aed6bf4d248f9}
\pessHexLine{b382a3fa8307e3ba360c816cdf2a68fecbe65a777be34bd054d1965ccdf029cb124be46732d09fd426804be4a281c8b99cf6d4448a536d52157e2eb2f293a2b9902a5cf5350f29f95155e839b10cedef32ea2e03e4d735245830fad41458dfd71c1a7cf1a897a270aa95e0495a6d4239b586aca81ff54734f9d931e7cf2b441928cafa5b1e84971912e194227108c5a0a03ba748f8a2dc3e9caed6791aaff4c7}
\pessHexLine{c0f79b540fe00816700c57afed51f5407bc1010d9247fae1881e16fa61410fc7fae1b819715f9bc6ffeab59c725f132da44f4b07fff799f500fdedf823c7d6031d63a3053e1c8f778fae4792919e381674ea813cb57b72bd4f7ce8e842ce86a8063cf8a939684db375cdcbe30f1464a4b460c45150879bd48fd08c9a03d5b766d31ddec0794b223a9e8079582c6db107353f324a94338866d2199c87646c596e}
\pessHexLine{6894bd91f047883057ce6e5bb9d6923d3a980bba409c53d2a31fbdca43f163d7d126c01407a7ee48b051240af8aff5dda3b9b56bf3b3b206644089a1c6586bc152cea82d928e936e6dffc067a52da5088f9a001ddf6dff6f9cc2791f09e57db4fa430e4e39dec39caab2b4ba052c58290ab4a84aed69a2fe3a41ee2002cd25a1751fad08acbc2ad870faf2b55e0b4cdd301a4e9b261fcacc874f3af6753a54d9}
\pessHexLine{831287a55ee92377efdcd32e73aba36f73dd55fb788f0246e367bfa145fd6cddcbd48d90da42b0767629b86124ffe6407df0193b4dbcdc04715bbcd4b33edd1cabeb63fb2f2cfe0b504b030414000000080000002100244656d191090000f023000023000000757073747265616d2f504553532f44656e73654879627269645072696d652e6c65616ec55acb6edbd819def329fea21b0a553849baf35445e3c8}
\pessHexLine{418266266eec698d315481228fc4e35024c3435ab283ec8a01ba2b8a5e56c56c66d13e41bb6ef77d083f49bfff5c284aa66427769a2c66a8c373feebf7df0e3dcfe33a159e57d493544624e7455e567478707414bc0eb337227e7e3129657c5c8699e2575d1b872253e2493acb4b5925f3832c3ecef19fae9d2fe5b9380e27a9782d545e9791505be91dcbe88da89ee632539ef78b53b12c72254664b72b1155}
\pessHexLine{32cf3cef8b073ff27e4cc789c0528a45113f284a391714663195a210219628668aa4aa7026142d202565610559682233124b11d5861ad3891230ca28caebac12254985c74c5565cdc429cf2247bb0a658695c905557c0c6fb0262c656f1242fe2c0ee845a54885f3226539a4163b2c2f340d712ef0f4b60eb3aa9e9304bb905f53a575078b3958784508c3e453cd05269ec92c4c692a33eca744aa2a2f2f023a}
\pessHexLine{0ce3180c8cee693811a9b28ae150966a193d312faa0b8ad250291981c8045e8d92809ea429e46711b17b9ae60bb08ef232567d925994d6b1cc664c4096549521bcd6f7c252807e18558634856929c298d50ad38bcbc6e48d6d03efc1179e978573a10a506839da00ec9005f7bcbc80e99fb2e9c1725f564fe2586a47356bf9b2793ec8a29c4533a7d65168c0bbb1f8955c563504d7cc9e872a7909f3759dde97}
\pessHexLine{d9312b6a96f16be3fdcb704146ee83157894a8c679a11d380f97cf05dc3601fc14fdf4a1feb7b1e1b58886a20014f9359fd6d02044868c6be19d87a5e448a17705edd1d5effefc9e4ebf16df8a32a762e479b1985224ca4a4e25d4f48b329f95e11c3b3b8c171c9ab73df24becf8f6ab1c40e9d19e47f8f77445a414711d3188a87007b07f806d57dfffdd77849fe6aa0a0a841620f01b18837f779fed058ffa}
\pessHexLine{8647c7d1715e5745bde5e4d5f7fff03cc02a4708903d108fc5dbbb28da28a0a151b66589b7ca4f03f2576676ccf1a634f8da1b50394d016c443f02a8aeb4cbd839a5f1e37e8ea0f818a98dcc6f689f32e40644934101b4d9445ed03c91ffcac0cb7f9141168e15c7f93f7fa5cdb55ecf38d707be0dc97d9bb3ca3a6b0e76aa4f2db97ac13c2c0a111b81a7389ad3e0e794f332f9d02d364f937c79f0b696e76d}
\pessHexLine{13772df67a2bd7b78c38d679e99e2de9b7bdd4a8b7ae9de63bd044a823c9acdcc056eb0299e5d146cf23c8232e567658136e80920276b1424d34b9fbb425667fbbfbad2346385c2ee8b4cbadda8abc2109915493376c0376d9925dd612a9cb33b4046206f44c2e05d2b5402d436d5d3157728672f8cb160da70911588865454bfda3a51738f6c9711a5739e7e3fecd1c9c8657dffd013af4a9b353d1eac222a3}
\pessHexLine{0d5b6ef79023bb9d5c14aa6a987355eeb7d312f231ecdba4ee26971f70bdf55aa9fc04f63ebe280472f933995578a293119d0e452463de71f0967fbf8b350becc526140d3a798f06ad94e7b006b9d06051c6972807635d92c9cf68e180ed0a4536223f613a19fcf6987e4b0b170cf092a68e3757dffd11a77ee06074e7fd841f2774f5fb1f28e39f97fae7801ef6ba02c9d04c184bbbe283257e5d33cb05412a}
\pessHexLine{966142e0b4166dcf4d43e392b6d64d7b8cfcbb1337964a18c50f1b74aa7a820296354f13cf42f4f416fcfad71b87b58460eadf4683dc11b96195cf3b681d2617ba530b0474b0dda16e4cbae876ed170d4e597cb5c962d8f4a35d55dd303902f8f55b8587e6d56e42617c0621b3d6f69523fb74708e57816eb047ab5cdfc6f21058b21d9c890507c22192c0a57048d4283e6921f8a3b1c9b97ba851732f68dc42}
\pessHexLine{ae137fba8bbe1ecebf325381e9eb5b39508f4d43f4af99e214630c62d5dc2552ec8ea05e2a77ec9647b8f35a67a4fb1fcef5d0b1e7bc62fe374ec5b83949f05adb29094f6c0fe889f6f603de1e9b19cce15561822033a7e8253da780d9cc4c5d49a828cbddc8e4b90186672c6347633d0c6dcce04bde3b131993e13830058567cd5440c0ca4c5bd85c2b81490d13caf53e8ee97062b9474c5a34dda28d3be1be}
\pessHexLine{ed046577918852e0946e46809c0f061fced60ae32f1fe6823fe682ff0daf04c254a9761c42e1718ee134c14c77ffd13885a3f2522ffd8d494df1f850171bf3467766ceee430da1cd487ae58473b46c30a1a8a2ee25de5a976149f5dbfaba1f8bbc4403f175c8392bd601687e35f1386a42745ea763e023133382c87eb3cbae8d7ba60b385837a70e8955dfb0d6036ca9fb5558ce50f5dbe5df445d971fb0668f}
\pessHexLine{0dec416dbe61d0e299f49ca3acc79cb9b00711c7e6da32c5b84b153d31dfbefb3ea323faef9fd69cce78799ae412d179861dc5aad728a0fd1edacc81b9bd7852d1195d068f3e204c3e64da4961d0880dd0d107ae6beb88411a48c762367d73c104b4b4dcb18e5521226c2bac32577ff99753653c1773ab8ee1fd02aaba319e8960b24e8ae05190098d361e7c8d8c131e49b0414e29612c5c068f8373e4c29fe1}
\pessHexLine{1cb095d981a47382f1dde6d50cec9b2ba823f6fe59cf1ec67125c2324af6610b04baed49019d32be6e5558f008846ca646d0b18f7b379f6a98616ad69766e45fbf070cec7ddb6b73f1d435765ed70a159589180e2255a2c9d6118f5876f8586fffa3fe8d9e1fd9633c0bc4723ad6118fbe6523949b6dd3b4b731cf7d5e6b3374742fc7e9e83458ddf745c16323b46f07c376b7da6cfb0676f4b1957e429b37b1}
\pessHexLine{c64b8d47b448ad717dcd8a1f38b0df67caf0b705b266e1a27963b4f73f66b6bf29635c1bf55b586843e41ea0b1a27cd3e95e27383e4ebdc7a3a698fc5f52633b94d7a4db752f62d5ddb5c564268e0e55a4b21acba9fd50905458fbf73f7532d8bc8e32c114e5d9aca447de66a6b95d9a7149a6c8954e32b7b97c18599176d7ec3bc59e7692c2d2af856eb0f0867cbe4238ebe90074afed8375b9cee91aceebb1}
\pessHexLine{fb492af94d41ae253b05be465c0ab4a1addca32f6d4bb7127acc9f2f1c1caf25b4bbe7b24f61cf26cd6d2a6f8938aa973b2f31ddf7bae0b6d43aac6fec73cd05631a7701d426808a1bf1cf69d44f824a7fc7f52cdf6b6ed6996772224a15988c192e6c2db88d2756795cebb196cbcf50bcf5d47cb02cf20ca32ee88e6e51f6bbcef5da9f62569efbec31b1d7a2e2d0b4db60360cb605c0ed29755ed2b78fdfb1}
\pessHexLine{1a69a474de1d76c93a5a1f77d792d6686b007ea4eb3ef154d67c9ad5f5528bdc7c643ce3f0f2773a5cf7fd1d34dcd746202b68fe2ac0e7a74ab2b48a09f49a010564cc75d7d608e3569adeadbea5bf2a3428b0dc6ffe34c0cd3258ef18789414e7c26d39a3f71b517697f05a0b8d0d13dd2a0836cdba15ee77eeba8c2bfabb3165ddd2df29b3fb7a732d478d362debbe3c7f02db5ad2039a8ac561284b7594a7}
\pessHexLine{e7a2dc664f9677bbd68658bf8587dd16b08ad9af51dd7f61f13f504b0304140000000800000021005d997ac79f080000c22100002c000000757073747265616d2f504553532f44656e73654879627269645072696d655265736f75726365732e6c65616edd59dd72dbc615bee7536caf0ac8341249cec47692b6922c8d336d5c8fe9d433f1b098257048ac8cbf2c9696284fee7ad3fbb6779ddcf4a27d82f6ba}
\pessHexLine{0fd087d093f49c5d60b100419192359db654322688ddf3fb9dbfddac8897298c46e572968a8889ac2ca4622f4f2793e019e4153c5fcda4885f4a91c1c6356f92228593a252a3d12fdec26559543065f5e20a22258a7c34fae4e14fd8b7b99817326315cfe061222a55c815cbb912ef8115ef4126c063862b18e0c38a95c475cc523e8374cc781e33094aae02f6f093d128471a55c923308218394f2f215a12bf}
\pessHexLine{c07e1b8d8a1272a6053d4a1785142ac98e45fe5ae2ded148255048c82cfb302bf2827d38624fd9eb55093f300ff0eb46eaecc8671e67335c73fdbb3ffb23861f2fe1f4ccd9f5efffc2663e3de32304bf6e34e47ef719577fc5662bdc2c72250b96e037b8e491d25b133f5092e715f3b2651aa610d23fc53ccc8b3c874528c522518c587a2fb80a225ea9fa150b7d7f340234db360bf56cd977fc2ba88aa58ca0}
\pessHexLine{aa6d79522c7325f2c5b15047712cb4fbec6fc565cfd6df884bb594489a483de755f22b74bce3148751dfce1bbd56810a8b522fc9f8e573e052cd80ab8a1d7eaa3fbd05af207a06a54af4ebd1288639bb10313e7ba52c169267e88f01a58297e62dbaf05c3bf88fbef907fd852e6a7634e6096a6248a1620de107ec1dac7abfd4df8214f2050af1809de3ff87b56073f43b46c04749b6ffe9e7879f3fda7f7cf0}
\pessHexLine{88edd59a36e4ced96fd9610b7bfd32c488bd13c37d0df13e8306cccb7c5ea4b1798d8f45060bde72367a7e24ebda58ebbc138e984ce89182a2c88102a72c2ed8210b99d76a6d77faadc086e8bac4e8c8302d16e10c658c7716faa9c909436b3a86f303a47da0b5ea23a6abd4c5068e5d37109d03f4f5265a7d13a52aacc4158415a473e61d206eb64bec90291b3a68e3dad47566f2662b16432462b05e43f2c6}
\pessHexLine{8f86025aa74ad0353b720d48ce413b21a7da85f59b2f8c0b0d1be34d576fcc2726e11cf3e81de6499be7b42b4c25482e704b85258fb3224f57ecad3616bd561705a93965cb0ae5c5a46d813213796864fe501a4d7fc07df01d606e2fa7b7877b5d558856a915d785f115cf1780c0651f24bef8ee9b22662596ab13220b5289b90044a9847819e197d2da8fc906949bf5ef62e9041dc4b3328509591e39920c8f}
\pessHexLine{07524b17a895e28a9c4e6e2d2d203d49729f62979043ae74eadbf71d58ca0bf696d0532da368aa7f8912ad69974c9fca1e3bd08b63f255edaad64c53c6b1469603384057ee0c05add0c888b80e03e280bfb479a42b62fbda30468812e36e52a94dd99a900c8eab3ab55307000599895563c196ed36afe2fb37858c7f09abee0fcf202a62904193af494b67ade233643973e3ed64dc2bd02f39fe0c0a6415b480}
\pessHexLine{21eb80243b8dd99ad55ab1cfc425601700b188d0ca6d9b12431549a14bb9869f91b963dbf5544d1158d786ffd510ec95b6b5187cc00e6e53029dbc9cc29cd2b24d52ed56d4efc4c7f6c06675ac90772aa15bd5b235364f45ce093cadf3a2945715a200bbdca643f6b05d949c3050352d807756f7dce896335b5ace6cc1f56a0144de62c952feb6c281c392f4838b42be6bc86932984f3c45bda686077bdb6e75}
\pessHexLine{f64d9b2d8dc99ddcb3857b481cc7ac6531663ab4335e861192761e73918eb54a26f69799bb801e69013b7d8f81104486148fe3f00aa13eedd52e72224e0f4dc9ba699e385b1f271c83b5ce9250897809c745bc6addf51f8939af8d397c3866f932c34623b72da2d9eec867912afbb16437fbed50e6f503ab75332f4bb4e6c6792ae8ce92618dc79d43dd8b6ceeb012fb7d916be46116f035877ffedd8c8cc833}
\pessHexLine{0ec96b6e0eec44f8207987c20d8a211c4b885b3f87f4d7f4709bf593cbbcdd732b2d5bc7b488c3aa07910233313a296277784dd8bffed0c1d8156d4a0a1119609536c724e5e9f71a7e5f19f01d51ab7115ec5b78758471ecac595ce146a2b01baa9c465af3a2f80eab12222457d6a25cffe91f8d206106592d0c6e4e417d8d8236d14644ae7ffc6b5206fb01c63ce582eb1fff669950bef4f6dd84375c45fa90}
\pessHexLine{726636bb72d4edb93a0699ee102ca58412d1621d699068e48cda91c10edb3c7f07920e9b824db66fcd7ee0f4955d31b7919bd67baa32152a14f38a7df9c5cf5c0af4d874928d5915b1d31dd16b8121a04e0a9157262777fb3b0d0f67238d74fd5a3c3459e3e8ded1c8e47693cc8787afa1325d8f5bc6b087ccce67ee3c3747898635e9e840ade7cd5d88639d9fde92e6c1dea6f9c27c7ae70be6d3fa647d9ea7}
\pessHexLine{8fed376a20a058637480694d294ed080b5d9ba86f7a78e79b2a62d724a686df13b0235993be4e9f8f0ae841e5853ec62eb41dfed5912ec5e026fcde6d9b86f3cd393ee20b18f59c178e21e9bad5ace4ecb75c7768bf57366323319adcd2417648944e9c5f8625b8294a0b8c8ddfc68b90c775f6eb5474f844e99b6359ec47de596e5b0f747c7369836a8780ab51a28bff753797531a39efe37a0414847981ecd}
\pessHexLine{f7e7be2ebfcdebfa4b5d1a5fd32caa3359b772f78a72bf1ed7441aaa57dbea3275cfc3cdc65aa127035b13d5155a4156aaff0a333d75a8d472dd6c9bfbe983874bbb01e0c090d7c06e87a6a3ee57b70990d199423772cc0dcb551ba90380de029b9ea33fd6c31deff478ff9ff86128856ddf5302577df719a18703ace7361d9274a322f272a9dedceabea7b94b61ddfbcdc021b5e93aa745c702721a9851855b}
\pessHexLine{5e364ddaf963623be049330f4f5ee06f13f6253b432caf4ac0195d223cbe26d1e8f6ad39646a80d5ed650ccceca9a42dad7e7db2bac70674ec8e28e7d63043077f2626a06640ddd48479bd937abf7b2772d3059aafa1e81ce39301d0d4cd9de8261a88d37299eae30a92c11aa5772fc5bae67074dfecf98daa6fb8e96a7170fb4ce1e6897b41432fcd6c864337fd3443fee3cf1e3f7972f8e8b32784146f082a}
\pessHexLine{66a6a486f9aee725faefe7612ddb7a7ceb05fef613ce7efcb56d6442ffbd704f3acd78f6b4df0bdf1c2d1d630cd8a23baead4f23edd9e740d7480239b7f79befe4ff0d504b0304140000000800000021005b06f28ba0090000a12b000027000000757073747265616d2f504553532f44656e73654879627269645265736f75726365732e6c65616edd5acd76dcb615decf53a02b93f698d668645972aab491a5}
\pessHexLine{9ce42447f5f134470b1f950722a1218f498005399226eb6eb24f973dd974d13e41f77d803c849fa4f7022009fecc0ca9d8a95bff480312b8b83fdffd032615e12a619349b6ba4ee280c4692664415e9f2f16de19e339fb6a7d2de3f0cd8a4f26bf7fcbee3391b32b6226e72c2862016f9e3dfd0d59d0943d8de2bc10724d029166092b18099106e1b4886fd933c968f82c48689ec7014dc89d90efc8b558f130}
\pessHexLine{f7c8d36793090712794603d6dd9fe5622503964f2622639cbc825545cc97a771f14518c648dd7eb6c892b8800729102b4ec5bd1e6b52e7f72c5829b61525b5c917c952c8b888d2d398ff5122036dd97356f822c36524a5f75f312a8b6b468b9c1ceca93fad096f5870c6b22252af279390dd90bb3884b19349b19434252ffb64f05eebb72ebc7eff97bf9297273623af659cb24a135eccb35571a9a81aa27aa3}
\pessHexLine{1b9059c8f13b1d1ebd981d1fbc387c313f248f0dbb258d3f91f96452444c4896ea573e2061c41e33f2fe87bfb788c29ed7eb09212b7e2392d0bc1c24af9a74198984bd1279d1795399f335857d008632f71475d84ca46c496b59b4b21e248cd1735b9a880216231c5ed0c2139cf90903fa77644e7ce2d4ba33ebdc5a019a6097c73096e068fe4800011d42ced452adce531abc63bc7625af698d13b2bfd7b17b}
\pessHexLine{29540e7181089eacc9dbdd24a7c4fc1a62cba9e6739341a73b2c3a2d593d5571644abe8508e4258c2f41cd29cdae80bc041d75b439d64b76abb385872d1031f61e42adc284bc236f6d205c9967e92a4174e1900b99fa7c95f62088e5818c557402343e48e85765d85606b2082ee2ef5943e88108da4af05383504b9f9964195051fa54596ca8469d858eb7f0295a549164e12a09e0d1053c5b90df922f635eac}
\pessHexLine{33e6055486c4f91a65813456c58cd2344e334d79165f95011624c27f17aeb78f9ba975b072be0fce3ec6b49002c8133273c9e3924453ad67b12a06a85c2b329a157609af704c9c2082d281eb4cdce52d6137c5376c6d4803717ca0e486c02c6918d7c22b5271c07aa8c43c64f75bde27e20e657251172530a14c21018e36ac3253deb1354eba597192a095a9444125f3be157767f132eee13330fc04e5bee4e4}
\pessHexLine{f38d1e651450e9ab64a326728d7b24de2d4d1a5946e18d85fdeaf7c52d9311945d8a7f677638dee8069b5af093cfb731af7da19ff312341a063e3ef2419438ec9a490be96ec54047b76ea51406e6a9d97550f0c4f500b8270341584183a0b9d97d41123560f7108cb7ca2f560570dba3811200c68a8107219bc9513a31f13e82f29b1624aac4e5202efaf2c38c8b2e4d4e0c230f8d095a613acf1a2e79c5a5d6}
\pessHexLine{5a64074f88e335304784ce9f7ffc68d15325174fb15649e7a8e139f43c9c710b2f2e41565cef0f9508cd3cef5600a2590609afd57778f5a752097e2ab880f210fffeceef67aece7c4bc619047916d64aacf1023a329001324144f99291a3e747c7c7f383e7c70a27adfc0c0afd9bab2c89caf49ba95a0b3655a56c40f3c28772c31a018aad91b8818faa104962084410c9c8db3c82cad7d92bb7c12d36330018}
\pessHexLine{82ca18ed1e17ebab66ba950244cf3fb96cabd9fa2eefcb368a57dc71b67fd4d751d599f47f3c953ef995f63245993b3677dfe738674c36310bb14a2f7bf00f6b1de0a98ae0205505cefbdc086925a13ad7076ab99f50b964ea15c6da5a2e5f2fbd52af74c95aaece7079a76cedd1979e1e96fd2b78b8e95f7ddc8738ad56a252e1bc5a7b896b3b7d6efd7abea1378e2eeb39fb30a9e330fb3ded05ba51975519}
\pessHexLine{2fa302397120a4842c8843ab3ec0b0e1344afe4a8a52f74fb69e57d816e957879ad4e8f2b6e753932adb464bf737990184d8afa62d12b1c44806e05dee0fe03bc127a731dfd07922159d903044824abc42520e4e53c6da72aa673600b6b25542db90702b84a2048a6a712754b3aa044e6c2dfd3a873f6d059bb08155746d1f7568f84abdf160023833047b3f50bedd0e696aec9ba46579037a93ce190040cca7}
\pessHexLine{d424544b55eccf3e269c2bb2ca41a965cab6197b8448ddc5d903981acb96eb29e91159877bfd996c4be08262a0e3cc7d8e5c811d809eb3e4460506cb81896f11bd2827e3f9072cd0bf3040f573e8aa30ab08d4d58996dd287b8afe36d5de34555c4f5520829f17f8697e65771827e5e9f2395fa54cc754054766c6cc942a03328d31f916a281489238af4f1b0610259b7110803f1451cc55db8aa170dba1c1ac}
\pessHexLine{debc6675b3f65585b92bb8d6d6188790f91084689290f11fdecee0def3792fd075a7d38c22f9a31e75e81404a10deaa3a8cef5caa78f5149bb5390ab9cc2762d64ec788403eadeab97b37aba530a64851f157986dab2cde1f38fcaa1e9693ea1b85896bfceae9050d7883b4f33acaadad975aab76bffca8187ef5f17f41f3a88986348e5aa9d489c4dd19be0074663861f02fc8ff13750239d16add650426afe}
\pessHexLine{c48e12b03504b67a7bf2016706c37a9aaf81bf0b28a0d3ac5813e78d7298dda802b28addf73ffde37b26855ee66f33728bc2fb9ffe69583c332c6e6c757e69ef55d0eb848defbeea73caaad54adc6eb7d58c588bf204abb79dfacc44a9b2fbaa73768ed9e3a56615401ed2827aead9496fb043f243a431e78853b210b271b45b4dc04dea7ae4a29707146c077c2db1952c95a8a82553f6eb1ea0daeb4bcc0c33}
\pessHexLine{fb3ca7ef924b93812e22f4f168c8be66ad5ba4d0be13eaf8cfd580f3335407f42e55048025fffe57bbe3b54f8e7a40da685b075fd95a75c6c9f68bbc9c15ab6cd3c9f82f3f173676b7eb6d2cc45e6e3c747af2a16e313b3deec09bccd213dab7998ddabc25cfe60acbd10a802c58bb9cab17291a81e0b7aaddcc3128c828ffcc82bb6d4834d3a38d75ed089db9a5f9d4d96733d0f4304bece2a6e4e61abdec21}
\pessHexLine{c78dd6515c0fcb1a8cf6f281501c0bc7faf0b322d042d1e30d96b3d1d55f1f4c4b634d0d36b419edb2edbb9c2e9962c187428183c05352e0f77a54593035e4d53d6f4a33e8ed7979ed8b431e276694af52fb250ed5cbf35bc6b1ae42628486a18fd9d454860deb3bceff81154da15487fc2d36ed336a8b40373b44d7ae8edcbbe2bd64058db91deec1ee587da84f0308d042a4cde5e6bac3868c2aaa6cc05c0d}
\pessHexLine{250fc1100cc0c2f6168344cb58e34ea752f2d84ba431b1aab4896f23a46ba0e677665a71ae7931ba615b43a17361f591908bc7c917aaf2ae2da0b96cdd3ef614e9cde60211a19adfff4a77e1448ad41eccfdf9c772b9fe4ee5cb9dc59dae6c1fe3cab16dca6529757543d58f1bf0f883f9f1d1dec1e1f3d96cb677800f369fcf76aefc0eab2bb0cef77772e8ec598339f701f7aab5f5f4e5aad3b862c43301bb}
\pessHexLine{7fdc708b5a95ed0dc5f93789feda95417f937d9ca0bedaca7ac912b4ab36e464028eb2e50bafff01504b030414000000080000002100093c5a32050900004c21000021000000757073747265616d2f504553532f44656e736548796272696452756e2e6c65616ed5594d6f1bc719beefaf788b5e963135b6e416289c2aa8f561d8a86b1ba6831a150462b83b242759eeae767625d2ae6f41d1f65824c8294851}
\pessHexLine{04680bf4de7b7acf8fd02fe9f3cecc2ebf29d26da34632e4e5cebcdf5fcf0c47595c252a08f2aa97e888f428cf8a925e9c763ae244a5463d9ef40a1dbf28f448bd5426ab8a4899959b75a1a2d2ed3e92d1a72a8d37ee3fceaab454f1898e4a9da5b2981c67a65cbd7194cba83c4dab912a246f5ebb3391c6e848269ee47898e908a6fde24c8df3cca873f2444659a1417077ef47c18fe9d55051049244958a62}
\pessHexLine{369a4c965caa82ae7439c412141d97954c2885fc4b4517954ccb6a44899297b02e6006892ea15e42d1109252cb0f2a50dcd847da505ea85c162aa62c8d94a027a5a148e665c5af1cef2056262a745e6685216c2533b404bd099590a2f460c84cd9d724cb528df2d27c68974cd533eaa2526909318856604a3950541965ec3acc880ab6d01bd1d329f55ca0049dc2da4963973585d50611a2d40e8c64efb41d63}
\pessHexLine{4a644f256d52b24826d89124da606f9b641a9329b33cd7e9007e8cec6b36dbaa27a1525fa7e04d438d6d9027dd924c65327903239def6532c80a387e2482bdbb419082d0c0976a29295f56086196c3db369920f548970fe3585bfb66de757244877c561c6563fbd9515a7647da3f3cac453f9557e4849c8e5554595fccef00cdab42727a195576b3dc6e19c9f163b8a5ec2989d0deffe93dfe59d8f05245272a}
\pessHexLine{475efd84d70238202bd4a8498dae290be40cbd7d4d0fe8d52457ef28fc544df0e1355dffee4f74fdd9372d0ac7062f9ec28df4ba15107ec2215e84f32aced796f0127e8d25fe4ccc756c5a625f3431a4434ab354b5e88165dab1aafc2a4b330a3b28b3d97215a5ec25ea97e0c17cde5332041d22b521acb8a2b36d7874b3aaccabf21cc94f43bafee35f40abc65c694b0ad614dea14e280d039458dfbbdb2579}
\pessHexLine{9817d9a090237870452289176e155eef60c7f5675fe069c88ffb74fd876fa85307a0f30cef3af4737aa4d3128113912c620a9fa4d01749475e4a8b8d0609ba0d456c7f64db54bd0c0e43fef70c5b56f6c8456f3ae9fd2aa5840d90056f2b94789a5d9de881461e86858cf5543e4542a7b11ae3ff24bbeae8378a0e3fb25c885c179f69a49097a87e893837d1ab159db2e9b194445ccac4fb8249acdd5b086f2d}
\pessHexLine{d6800d8a8ff32dc4c651cce6c7626490b874e81db65be2876e3ab87eb4ccd67bdab3deecc7704ddab4bc7fd7afd77e673366cb6fc6e4f6e6d4ab8b1084982a83820ef0840cc494a4a429c80db95447b756ae6b7fd7ab9c6757aa7081711eec72ca7591703a5ede0e1d30d9f7e8616487f6488f55bce7dca7a6280203ccb676cc1d6e0d06ed03c9e5a6d848496387b29d71c1b43f46593ec12e613103cccb9045}
\pessHexLine{7646022c60d0498cb9be1db5683a95751df5b3acc4dc4c4b41186775ef2932e022f331c6ddf79fe1f4b16164b06d17e22d098f1aec5a0dc644edd6994cbfa9ec3d633b4598f3a682abf56cc2b05e9366cf4e9a90dfd5054c74e861663b83409dda5eead49d9d98b56a0ef5b15e2b41a8c006ec0062592ee47592d974a71bc09f01d095808d405c6779965789eb92eaa2cb713e07cc63d0c5d90f92b714d55a3c}
\pessHexLine{cf8d8f2ef483da70c81d1b4d718007670e3f350689032b134851ea5401c3738e5b1efbf7e8030aeb743d42aec6a6d116959d0e006aee1086fa2a09bea9d985fd7af796fcdeb97a3eae11ecb4806cc5e213f016e347878b3dc03528de68e861a94ab08236e0a0f1c20e0bf31989a2890f34d028c918b0dc6ea9f16c815392ad60002406f795cb5caee7a2da09437cf7f97f75542dc0543105ace173073a9768e9}
\pessHexLine{5f5fd27f004bb0e509747c06a488e307c0df4b7b2ab979d23b0944d75fffed8d2a3247d6dd547b0b1caebffebb57f1649ad5aba7a9df37b6a9bb0b1e596c4cbb0d7887c30e3fa2937ad651d282169e2b8e02556eb92e1f97855de491b08cb06aa0e6b156b4eb44f47dcb6bd1cbe2092b31926534a421c2bddcd86c515801bfc56ce4535fc166adcd3621cb6c34452e39c6271fa2424b1b2e1ec6841af5d4b2a2}
\pessHexLine{1022f6db0d17a21de80e5a48e1b37337dc84cd4caf3e1f6958f7305ce575df3476f2f97bf8bdf6cbc2316f9a267c3689b8eb7ff7794b342ded672dd1474820399e714bb8783523dcc9bc5620b41f4fc7392c4f676ac3b30f78a6200784ebf214d6d18f65298561a3efb854150b7300a0912d80dfac3667a2193435136efa63e3db77ebdca568380f7996011e9a6fca2b5668cbb5fbd30ba0378dfe92f5fd0586}
\pessHexLine{bfa2a9af0f1cfe6a23be257d52a1fad40c85a92216c7b27ab2a7f15a2b631b787dda40dbeef6e1d95becdd218f8ea937c0bd7688556cb1f99ca6f1ab0c7fc41ab206ceff009a78cc88c6031a98d3de606a7b43d7f1d9d8de3c0a7d1a73361a7bf743f4ed3f2da6eaca24b15a38d4d34f562cd1d97ac67571b6370a77c5dc9e3b64afea42361fbd2b96aadb2eba8272a7aefbf679f6b0b596a73f61cdfd067395}
\pessHexLine{b0fb79fb7bab05afdae1f234b017861d7757bba91ef878bb3e3e8e7fbb69089b72b139face39af6e36b7e1bd706859ddc35ed7da99dcdda43eb889dac9040c9f523e021518f2c24dc47b14620b5ab6a8527d29f4884f95f6b2b2d1ced236113eb0267fd5a2bb74df4a68fc7653ecdf2f90e7d3bb88f5019d19144bf9c3aef5be1c3e5a0c796ebf79b895908ff93e782b54ef79f7640c8a6fff014ac162ff4c78}
\pessHexLine{38a0ebdfff9566e24576f570f1d5c1d6352aaedc17140ef58d272d30bbf7bf0d9e8bc2aae0c1496c375fd0bb9b98e34994e828082e65a12dba7f7be102f28ece9ea9df6098d1050a7bf9801759427b788fdd95aabf7c0fdddf3af0eebe55bc48f8db8a0bc6a3b351afc33c13f9f5519fb7d9692e9ed7c753a7c52e47c06df871026d2b973180cd86c678bf57568391e2ab439ff935efc57db94489a483c7f537}
\pessHexLine{5a8e71dd273eb0ce594d723ab6f5eaf9a273d90b1224dc407afa954630357077af8a07aaec26b54c7209dc122399e71e647baff12b77a2432a3557e44b5a15d9272a2a77b2339807f2ab546d681852d574b6406b1871cb7af0796bda129b12f190faffb24ec2692137c1df1a736fa26d5adc2caa6d08da37b2dc841e5d5e9efbfe39ed8e2b5c5f63b81fa2f31b90b792a9ff3e7e83e7b71b2ef3697a7360a670}
\pessHexLine{0f80ba1920fcbceacbe87f03504b030414000000080000002100fcd03b5b4b120000bb58000023000000757073747265616d2f504553532f44656e736548796272696453706163652e6c65616ed51ccb72dcc6f1be5f31a91c0c482b88d85d2e49292ac7a294b2cbb6a268c372955d1b14080cb910f132809548a572cb25f724575f7270be2039e703f211fa9274cf1baf5dec8ab41cba2c7281999e9eee9e7e}
\pessHexLine{cf2659b88ee96894afcfe3282051926745455e3e5f2c9ccf6fce8b287c1aa58bdc0f68d78867342d291ff68a96d9ba0868391afdfa3b7a9d67255d1231a5a4411565e968f4f0c12f46bf24bf4d2929e8baa421091100799b155725ae3126511ac4eb304a2f49e0e7d5ba8031a95f456f28a9fcf318a1ff6eeda7d53ad1934854926a4549e25f4709bcc82ed8473fa8d67e2c679fc75970a5e794cee834f6cb32}
\pessHexLine{0a60484183ac084bb13625147e6725e2901751421f06d93aad68f130a617954063cc9628fd248f6938aa8a88f2270ae91cfe01e0150ef5d390bf647042f89d9655b10eaaac20175956c12a690518bda239ad22a414274f497c02a001c332ceaac70c46a1c7307024cc605c9a552459c75594c737846dd0193d78381aa57e42398d9aece22c1d65394dc9290282ed3e8daacfc23062f452cfb26bf3fd228fa30a}
\pessHexLine{1e2430bd8277ec3387d2250be6c397484bc2ff7e7e4d8335db047bfab95faebe8aca8a0fff2cbecc8aa85a255f47d748ccd1a8a49597e56c3c30f973ea17d539f5ab92cc0ed84f63c02b1a3ca379b562af47a3905e90f308465b79915d167e421e756dd979c9dfdaf0fafd9fff461e3d21eec1c9c9a1ebce274747477372af738bcedb2884a524e83f90295f510ad5d045ad055f572f3f22c4750f272713f7f0}
\pessHexLine{60363f981fcfe6270c8dc55054e6a311c84c56d084e4d95b5a78209eb8d019089658cc5a9dc19f2e79ff977f9033fc886f7cf6718ea8e05a67008a3f929fe61cbd177ee580d87931f5f82f381f0b62e163580f1fe3af22ba5c5504d659f9b646e83c4a3d4123ef1c0813923fe61ca93fed42b3337225b602f810c07fa1b6b368ee4e8c08e1d16fa26b0a1229cea8124727a46550444c9216d13baa685903400d}
\pessHexLine{bc24f11d31f2290a5ae72cdc5dce097b7838957c446a4e1051dcc655cf6b01218621d6049e5ed94e9c5d4ec87db135178703f71eb181a0b08d33ee68414491ce6d851d5f6d3639999dcc8f2627e692c85f727e03e0563e28835538c1070dbe32760335276ad8991a96a5540c231380b83ad363e61d63e6f531f066a2d928c920e7698923c06d58d49c376fcd9bf7cd9bab79014c3a3e80f1bb8a0562259970ec}
\pessHexLine{9a889edf902ca197be5ae3dc2f516e5ce49fd5e4a28d0ff933066b72e8ce0f8f2733832553c5120256260ed81f84786cbcc5c10a3950d0acb628d902b94b3042978502f204fee72fc0165d2aa4619f785aac0f210e602396b1b66e5eecfe607a3c9bba47b359a74876ed5f139f43eba09fdd250701678c4187dae2969c7d68d7c9a39796742bc12ff249968201fe4eae020e46162cc99af9125dcad258ccd21a}
\pessHexLine{1ab5da212a4c0be0863488426adb8a27579f004710397e7e27f389db4b283e63c50e7e0dfca4019e8d4ee328f5d1f28a6dacaec63079a9562e2be03b2c8ebccab5f299ba07475353c804455ae0f2313fda1aa2f0ac50c410c220a56a4a4cce3f211a8713d06493c10233e31a130f4d0bff2e49b1e481b6051d0c91514b5b7561bb7571110b354465da2b2a70c2703965109efac1154d0d87018fa097646946ac}
\pessHexLine{72057a588814132eb5612d7917118d4366a760af57f2004f38035cd79db9ee700e745841e4c6913065edb37a6530c1a0be5ef7aec92f571a40ff757a9101a9ba4df1a8e3a8a1a61de3e11eab53319614e7c766bed4ce13c0f698b30788ede0d632a7f19b5516d3d3acac9c28cdd7d537359f116934c0b554de1f90c70f43e1e279c4d3284aab9015bbe1b88f673608632e8982314357d900b919dae8f79aae4c}
\pessHexLine{f6faa95e0f775efa802805c68b15603277210c9fb98a697ab92bdb07fbaabbd3f103e9738bb4b9a4292d8097208c7e7a49f788bbeab1830c275eb020e85720316975935327f08b90585f20a2181b8b556ce97cb38cc12b8901fcfdfc3a87c30b81bac46761b7bcfc41c1dca4e193e3c75e2235a881f20281d915bd31790e5b1e221a8214da00e29f82ff02e263f50a08064ac1a960d9b21f3c38fdf93af6f198}
\pessHexLine{216a8a88daf1ec8b37ac9aea531bc118805efb010424726d4032583146cc67269d37ea3f2433b3138fb58ab6bb848ca77eca8f25667c79a6a27e1e6226e8f17f24680d71e932f8da47b15b598d8dd26877ca0cba631f495e98b73c4468ba320b3b98052e33af370a0d5bdaa362ed5b96985bd23f25eea0969b744aa01b32bfa4f1452ffd583c02508ab7e4bb5e02683e78dc93acde663a26c27c088fb126701c}
\pessHexLine{2da6bfd542fd871d163eb0c913e1edee3ad5b5fb7cf527fba071af9ead09b22461de6103e88e5059ac0760d1fff6ca7510204cdb296f92a42391c1121cc415cc40b28eb9cb8a310f501c69bfd49e4c1d953a261fd30b247ec512280d77a7a06514aee9d32cbcf178865fa74fbf7b41bfa54546f2e52eeae6bf7fdd98481dac715ae9ce212e11ac8059806fbfce424c515a4f49bac618225549710ed6d8b69a5d}
\pessHexLine{40f03a44b31105d476583cf614d3ce3237755ed73ec787c72727d3d9a14a290c4bb8eb6314d38a9ce2a780165504715ca81116afaff0f510d47512b116ce8ba0729d0a0990134e01b2daab4ebce25c6eabf24c6d55bde65b79b4215950dfeca94816ec6a21e47aaeb2119da707cb037500fdda0164edd4803cd90c59dbe33afc05cb0a2f5e7015c83dc77e28437193f99401148283be9ab0d5434c4f88ccc0d5}
\pessHexLine{b29e9bd3b2105526bbb8309852ac58547bd8991cecccec73eca66c6c773e8301c67fd81854b3a8ed51afb2cd70c5976645e2a130ea47f5cc7841038655ab20d4aa58809fb09d8e36ec9ae5f7b9c6a8e721f401afc5d2757762954bffa11954366505f5563b26688de260eb8e60d720516c8992b6ff04faf3ca485380b4a525fc85ce106ee0d4617569e6a4f0d5a4ba7f9e0619d6d391595fb10dabc1617409d3}
\pessHexLine{51db46e93740f76740fd9016e024d1dc2f7043e8a2705e9c4aaf468cfd92de70285e5de438e7013fb51d1ac79cbd6d7a6b778b510e876da7666352421399911c4c31a000f0f38a868c5ee057ccd84115a6607a329db8bbd55907273a8785602c133a4cafda3c17c77f9a195341562314de85445aa29042322c6ee55f15b9acc11bbca3fcacc0a4969e1da430fa33e8e5adc8d67db1c7dd2ab37bba207dd51758}
\pessHexLine{6d6c1c9aa50a811b2d198efe8bb915bc3ee0a1f3c16cceaad45ea8c854df9207fab3713fb9b3f915e0f77b3c039ad862bfaf24e33a7c3b9b9f9b76696c474d2282c14ff0c10e0649abddad4a778b43b81a9a3996b5385bef79726bda730084ae62f7403ddb5b0d57bbf8e84a4d60729b4a0da4bfd625319c4bed360aabd5c9019ae24c3a0b1b0e8847bf1f771d31e57cd4cfda985154c9236ad88205d230741d}
\pessHexLine{c070e5de2cbbca6b2b5e43334a68258d695051eed70b05b64fb4fca1f939eb1daeb6caa260937ee26073bd66fefc7ba6e19e70fdf6d9a6ecc93bc75501746ddb03e217b6d377b010ae38206e768fdca393e3f9897b3cdb3370360a000c2b4cbe017f28667b72b1f3f77fffb7dcb7870ea0c7f6c8c3ea2f802ed2fc2090f73ffc08fad3754046dfc1c3f73ffc73548fb06a2441e9f1736ca3ec378b28a2101973}
\pessHexLine{a1f12ea2a2ac60d67ffe55b3a760ebf58c40f69a9e9552d63c911083692536517ad14509da18a8b2aa186de18511f4b7f33d5af50387b8f6474301aae29d3371def8b13668ca41b43a1b2c9d92fa45b07aca83aead12bbd80a0fa23db45259c190b3b7c31400453c88fbeda77e412b3f92290f4fa3b297b96ed34aa827dbc8570262e7e2cf6da251f7980a6281a22be8454cbcfa1e59c45bf79e9aa67c0b335b}
\pessHexLine{2a2e584ab1016283f0afc4402e9467a57f491d9ae4d58d1640a33df4236b41a19d9af9165e2b18a8a68668a74643efbe89bdd74a3bb5911143825a0581992a2658df00cbf01379ad741db6dc5a429d55c82205ec353fdd81e312ab039697ad2b2025796dff249a795fcdb8b76e6413b7ad99602b079f2876cee5ff5d4dfebbcc7d97067d2796de4315219b78d027b1b7364dcd294f7388c996eeec2f91ef4c01}
\pessHexLine{b19669c324ea25f6aaed9a9e36ba67ace70b854b0833539fb0f84591256493bc2d8d0422abc8743a7248e93734e0a93711b0bcb6770965ba8afa7b79d19c54bb3bd1a0805b11925df3aa8de43c1625e0245b1f7c96a570b485c21632a704e127527abbe60aba2c9fd5d3138afc42cf8c3535ed80dcd2decf57e3ea85fdf7a9c7d906808c4b39a633672227dc352df61d526fe42f23fa864ad7e3032bdc3f5d57}
\pessHexLine{842a07edd8803335e6b20a76bde37860c4bae5b099a5990edad728fe9a87debb4f71a7b35dfa85a62ce1dddd3f3deed445965cc106328f19b996a627460138e0567afb5f21ba756fecd59a1f258e1958eab6ba169a8986929c3aa37ee8ee99104247eaac51ceeb9967ba5d010fa73b2a0738e49a3577202bd8d64b6c6e0823bd7fd0ad511ad26bf81d676f17bca28213f1c4b50a33cf2276b7d12f6e988c88f4}
\pessHexLine{85f2f22cc0a5a429bf37d7a61962f125bd019c9419c192f775e9f0bc9dc8d188c412986c8db6c7472c1f0b4d153060f0b4defead61f1ce1e043828add72c140eee245fa552ff7c9836e272db34f7b5f60d61f157b797f53c9b765c4f9ad6af2785bdbad1681f6e6947598189e05857eaf229139afe1b34537e874ce999505726f012ee4069f4f0deeb1ea2886be06d13107c874b8eab6f9a34a302369af3ba3b}
\pessHexLine{957b2433b5ecdec5a2967a7dac6ac29bef23f5ea02be532e446cb7bd65431c896e5a877613003a88c3773f9b0fbfde306555ff1d992deeb6707ab3c47f03e854df70c0cb128a1b5bafac20270deaf29da80b13b3bbc95de32a8dcb12b3deac74c2a360ae88d09dd53e805486b22bf1acbb8ba1fbf499fd0b43f8d1d7a640b187015611979f9f8b24174c6360a8f82c0fdb009ba2e1e221b3b601d636651b6c29}
\pessHexLine{af2743a5f584ddcbdb4a7c9bf507df33cc13ca2822d8827626862efa2a2c27a6fc4dee46fe4e9ad237e995be20633e8b697a0792a475d7b4163059cd92490a926ef784b36848b04a21b654c7ddedc79dbb3be0f01dec82341bbdd3ad41b7ebd6a0d130dbe001bf1504a673a12c797da363824616868a7e21ac2d773ad2095e44c4eaf5521bd2e19b95e5f75b3e610aec8e96e44ed07195d4ea8cf85041f044b5}
\pessHexLine{6eab66e3290a8307fc8c1ed66ffd755f6fa378fb93e9bab13c6d6329ba46f813320dfdd1421f3e3ec2bb725162c4a0ab5a7302aff00344b0aa34d43e17e0c38b97c05bbf401faca0ce57d9db67acd1aac5c688ac54bf02f6f289ae2cbff2758e6f21a3316eba7abc6f492e492d804c541b821088f9eca788c10639d93f7753cf03a7063b74f8d4c6291e1e1c55b7191ce1a96d0745b8add8cc9ec6cadef4343d}
\pessHexLine{8afbbdf4a6430aef09796f52e23e3aa1cc2b1eea65e02079f1baa399a0eabedf5bbb87efde91a3da7414dccd8e423799f6f116f8f16f93e2d69d8466d3c7d92e3d1d67a2a7a376b636eba2a69198cfb6d908103f691a5add1ac22cecf6353e8cb6d3c9d1fc588562835adb65d8ddd937ad6ef63435a14091811a13d908ad8926faa4653bb4bed2f1f0c103f2fc0d2d20848eca2a83dfecbb9ff22cbe49b324f2}
\pessHexLine{63a04ee2a73724c62f66fa5e7cfd15430ebf590a4e7b02ca6db4205594b0ef8cbac08a1861d94a030ac1aa41f33baf1cf2e0a1be53a26e12fc3c4ac0e84c014e5d753ab3ecd12a7834ade1c2bed384226b380171c5da3ab15e31a777bbc726cffefb1f7ec4fac22b71839e4f44abc9bf87ab1f026f6441149f09147b933b1f9af814fece8ea9cf67f59412022a69b5e6399cf66974d84b33b5dc4207fe62ac0e}
\pessHexLine{1ca6f5b8c0f08d33d5e0bdf1e3286c3bdd4259bb4a19be500adc6dfa5b8d12e9a0f41af78bc76d7f500e40f063d2cedd1a46ba9dbefd9a45d72f8419e0ee42f3d244c35d6ef590b44928b60d809b39c981be653fc8b69a67ae0800302fad9406dee6c1addfbddc881293944611ffee8445082d17de4d7aa7be77f384af4a1034c1479c84a1ac33914f60a7fc30d75adf5a65a08e532df8770b959a6610c73897}
\pessHexLine{0f75e8172fe64ccd77e44284efd2ef7b6df237a4acb39277d791bd2fb8d2b5a3f961db316d7b1d2fc682c3ce64cc36b26cb407b60dd207f508f289bc1d0b0c6faaba5e64bf4bbd105deb9e6916a3e50cd3cf6a498bca07c88baeca3fe33fb5d9fd5f3828ddb69eeeb37c596ff46142cfc8ea6a021b1e6d1d99c7adaf6ae03c1b8092f9450dfc140de819aa352b7ceae96685fa9156c577d628335cfaee93ae9e}
\pessHexLine{0bbda5f6891616e7ced9c4315dda83bab9ccf6269ec163dff6d9d1d0d535dbafb2c4ece762ff599d7d88f6d05e2fa00c68f746bbd78079f56e2b459e5dc564a5ee3a9a72717bd6d3008d3ffd42d473bf67a93b73397736a2266cf01e6654ec7e07638a3d415f3307bea9d3f2cd0d79a311e0dcf3edb5ff03504b030414000000080000002100c31d1ffe03030000ed07000024000000757073747265616d2f50}
\pessHexLine{4553532f44656e736553616d706c6572436f696e732e6c65616e8d554d6fd34010bdfb574c2f55ac266ecbb15f024acf2002e25055d1da1ec78bed5d6b775da71fdc10125724cebd7080bf955fc2ecc6499cd8a1f8e4ecbc9d79f3e68d53c8b8cad1f3ca2acc7904bc28a532f0ee6a3c0edea0d0f82a9f4ac54d5a8c5951e67835c3a8325c0acf7b798db3526abc81e6aec66811391cedc1d58c450612c6d528}
\pessHexLine{e4062229745594360e32019322e4ecfe0e2256961843ccb5e1223223c54406da955281f756e477a09045a9c528566b600a618a0215331807001f45a529a8ab24e133d4cbe40917dc20944ada0356a227906002a9155460788120a4026da46253042edc356da85ac1c5d40a916381c230cb3980d1a1e70956a02e59842d7d16b2a84bc985f63c59a2804ddd3e50f1ed23c5b78f3aeac69850e79f4952971a1e6a}
\pessHexLine{3881f9d79f5f60102ede7c18687a1b134384da87130fe879204597c8f9b71fe0ca0fde5b59096383f694c2847e84a3214ce0fc028edcafc9c1f110066a4885b5f1e9dc6504e009c418f19812a9e096e57006a10ffbfbb037c8a5ccaaf213b57029b5011d90801646f55e73a3a106e5fbc1b1155740dde4c35c136338d8683004edea7a1e61a5c2a21d9de4f81f0ab47a77950676f074d0d180c4ead476d8f9f7}
\pessHexLine{5f44de45563d2d837ef0024ece21bca3dc5cc49533bb53b426a813f01e95b4726a720f5cb72a0c6133e98d83eb2a8a5c029eaec55611d3d8d0b18961fef4bb19c9fce94f034ad92d425a5b3e8b094c6aa9b27ef997796b62d49c939c626ad21b6086b26ce4343627f171a358045c37d2aee2732d3974997333e18986b3d30b88d797ed4f59e09435e6ae448fb357135cf939ebbab9679ed9b3b60e7319651d6b}
\pessHexLine{e768e82381b7b66b62d41aba65d212a160264a1d94dcdc0cdc3e8ff41911688bad1aeadca54953e364a37e54cf2238b2ad4d682e75d6a025d74aa81eebf709b614788b506b0d3a72ecde826ce70e34d9876d755beecf9ef57e6b6edbfe2fffedd55da5edb328945a8906fd73f777cd796de9d3c6cf9d2937276ba6caf96bf37bb69ef31addd072acba5f2187b6bcec2ab53aa5456e2d178a78d7ffd35f504b03}
\pessHexLine{04140000000800000021003ae1175be60200000207000023000000757073747265616d2f504553532f44656e73655469636b6574436f696e732e6c65616ead55cd6ed34010befb2986137170ddc6e2802a55a22e207a30aa08b728b536de89bdc2de7577d74dcb192171e3006fc0f3f0107d1266fdd754109a0327c79e6fe69b6fe6db4da57853a2e7d5cdaa141988aa56dac2c5ebf93c8c857c7bbbd282c72c}
\pessHexLine{fb8892bf47a31a9da1f91bf8154a83a765aeb4b04595881bdb682afb728137b532b8843ec7606685929e7778f0044ea19162ad74052833c5911f0859371656aa911c2800b640580909c2a2662e11aca0666c00426665c385ccbd8d563287bc4163d000a3cc4fa815c8a672394a9b100e0e3d4fb20a4dcd32dc6af8435bec4c09693c4fd528e18ca82d558d853de55c58718db0431bc735640e0e935aab5cb30a}
\pessHexLine{8ee1a2fbe5c3640ebfbed387bbcf3ffcee01c7271ed077643a2be286e768c34e142bcf580d13d3455af1933742dadb1ac38c697a3b777389d50df44cbe0f739faa51bd51273846fff14c3f2c551e791ecd5669ac3a0d6937f3c795b4a49dec01dbc6efbefe84683a8c6ff04ad863689c66c03f9b1dd12860754ba54ab490b8b7479aeea1b1836e8f2981791f922ef47016142918edaf200698b51dfec195923b}
\pessHexLine{53b15e8755adc9536bd4e7d25826331cb38994885df62c7a314dc6de8738775fde311b72719d96981a2cd77d6300dcd02981451c6cb7bd6c43aac29c79ffac3289a7890f7204e90164aeb47d803a94fe3daa1d0d21777a2d6d21b427122621f1c3d9bdda64e0a89ad251b8871679e11655c4232e23c71ec34e33b775bba11d45cfa7c965d4cd0d642924730769ac54abdac5765987365437655b9ada191c41d9}
\pessHexLine{59c1648e3d4b74b98ff580d996ef9e7b105bab8d13db3dd61d0aa2118757ce424ec9643f269f049fb46b06ea6db2f7c9f0b7eca537b0700d31ce83712399aa2a880270017aefac24e90e4dc9fc5d9abb14b7d6f474af3dfd875eefbe7c7393ea5b1af60c4a96b7b0709d0434d6e5d81add42aec0cebf99f69a4a2b2555278312dd61627d413790166137caed2d003a64328024e8aea72534c639dcf1781e15de}
\pessHexLine{71efff06504b030414000000080000002100d4e3946ee9110000a454000021000000757073747265616d2f504553532f44656e736557686f6c65436f73742e6c65616eed5c5f8fdbc8917fd7a7e8431e961a8fe5913c3bfeb7cedd7ac61b2f76d66b8f8c1be306730445b646cc52244d52f3c74180200882dc3d1e728f8700870077f709f2be1f603f843fc95555ff61936c4ad4485e0748d6588d2876575757}
\pessHexLine{5757fdaabac879122c22deeba58b4914fa2c9ca74956b057cfc7e3c1118f73fe6574916461319b3f8f8337097cf47aff74c6afd324e7e74c76cab95f8449dcebddbbfb0fbd9fb1c3649e46bce02c40026c16e64592dd303fc98b5d16c67eb408c2f8827951c41671bef07d9ee7d345c48a2cf4a2bcd77b33e36c922ce2808539f38ac2f3673c6045c20ab8c1af3dbf804fee2f704c7635034e58b228d245c132}
\pessHexLine{3e0d639e53431abc9727d125cf06eceb82f9332fbb903781c6c28b581ef24bbe0bfc47300318235f4ca7e1352bbc49c4f35dc104fc9c79f1f7bddc835901dfd01c24445fa02d0fee526ba0e165c027f40ac20ca8b109f4f267bbcc8379643ce54588fce6831eb202848b9c5d2559702fe07e12f08ccd3d3f4bf2013b0c337f11e25cbc287cefd1249106b23d090b12234ba68c83587ad48979194e370a273cf3}
\pessHexLine{0a1eddb038299897e73cc3494d6ea06f48f34e323e1ff4eedeebf5626fcef3d4f3b9b1d4a7b324e28740bed7cb79e126298d3df7ae4fb87fc4d362c6467b7b7bb57b2f60dec5847b309d21de8606bd24e531cb7df813b067e1c57729f29564b9b8510ef82c8c6d9a76ec5d591550ad799d8c6ef16d785d2c326ebbf5c64badbf030b6f32108341f3101707d6f759587c1904b06a97b2e7ab2c9cf3175e3e3b06}
\pessHexLine{8db6117be56520d682c34c7b019f82ae83529e860148ce49b3e402eeb2c7ec95f8d687af1f7ef79fecf1d31e5b4e6c70254854b83be179b2c87c3e908481db9ca58ab4f33dbfa9fc022b9ec43e6ccc855057642ff73df866e3cc19b31fff28f8136cfe976073ccee30e7ab302e6e523ef0bd2c60ced738c767c9753936b5efb37b4865879d801a0ff27760537efc23702195508ced024f31bfe8c2c21efbf06f}
\pessHexLine{7f961cabd6a2c5535070606d114f9328102de012ec13ae5c58dc9463c2809da70c97721eeb8d2bcc138ce405819b4ce50cdd2cbc9815cc81ad583266488316d8bde02d6a3212b337d44937ab7261b4e8a051d02f99f30b0f8c7f165e82e550260298bc72e7499c58f9f995c7264250bf66ce0cbe79c4dd0438058a8c39363e852cff55b65dda64a267e5a5697443cc8040f10f89f1c36f7f03f77ef88b9035f0}
\pessHexLine{19b8be071bd2c967c9151bb6896a9a25a40205d8e59c96022c6f1870587a2d7ea5c37d6300366bca87563b409678e60a57d5ae535a5cf0c3cc9b5804a6756da783f0a80b5b25c29d653a3bf3c0a4cdf072be8850b6f087397a7b987d8067ad0cea7798445f305ed5675801735757c840fb1cb085c7921896f40cc7056b343f678b1cb1c0ccb00cd219bbcafbaedaad8295d998acc4176c8c621e7f0b576312f3}
\pessHexLine{0a7385ad8914f6158c321c124c7d0ebffe33f0926464a89d1148966e3c07f813f3b828a7d8575ce88ef2cb53f1e50d195d6745eff7d0ef709684feb2a64a699640b4810634aa5f2b39a1189259c5fdfbfee09910be52b6fbf73fff7c7ffffe689586ee5b15afaf350f6021e380fbe0bab33793dd8eb153cdadc95b7e931e20369e21965947167531e8ad722cf5e3584c4499db63c5cf13694855fb31ec19ad80}
\pessHexLine{a83672cea09703697f964e1f2c4bba8808fbb9a52cfb9a7e1ebee740df1f0c07f4b5360c899ab1ec8a9da9262e7fe7e20e38a73bc2b0a1270730473b03adc0220e2f99dbdf0a8713bd245515c585d1406e70c16382ace566077e09bc981411771cd3dc9c959b1994192c012c189a00b10eb8bd49629a39bf85b95780d3b304c311d29c92bb860e2986d458300e310a52cca651bb22f919620b7f3032d1c5686f}
\pessHexLine{ff216eacae6ee0bed4c29aff9bf9e530e99261d6dfbf864e95aec3e2032b7dee0331c3cb52ef1802280f452ddd00c86397cd5027615d219091a1a29e07c7814a7549318e8a4b6571d9d9c08f20d0098117509dd139fc04aa579281982f46585520c6275d66ce5a96d370076b584f1a4eb1d13717c1858016e655cef0335ca9cdd8db26838aa0a13b77d8f0e0c18307a3e1c1c6da63428092d0aee8b48b3b6a97}
\pessHexLine{1defb2521c70093c0ee65e0a7021ce8dcb388ce455be989b37f1126fca993cbf04890c7c410c41f97b9e251a76940b11eb20e37653a4e110d6a898662d6cd4d818fcb35ddcc6f0119f97d88816f0cba2e0f3b4f89bc2475d408f299cdb019f06ec397830dc7bf8f0607f53d863a282eda1805f2231e2dce57282d86edc8cfed7ca1da04f930e4da20d32f708223044e0d1b455aa682b0c0c80641fb3f6b6191a}
\pessHexLine{677da77da9504d51c44b02601d025769ae1710d758054bbd43a46be08e7cf8d0b4eae3168f3cd69dae1a7dda26d3086b1bd1a9509ecf6ade558c438ebf5d553bd837bbb5c62010a4a20c6723262c79015a2206df37f0aadf98bedd4f8070d5d6b087a3a6729d20516773f532f35ca613dcdfd8dfc13d5f1273b5162f2169d722dc47eb5059ce58e96baa60bd8459734c6b97eec5b271bec254732e2c2e666b57}
\pessHexLine{05b61f2f561503b8e05eeb6983caccc9a67d4ba140b3ffe6d873294aecae89fd067ebd1548b439c2db00c50e3071ebbbef8ea4ccd86629871633d6556c7fc7a00a83a29db5a1d04f043f3b03c18ee6a401f946c3478ff646f7479fc37f2b75efe093e03e958daaa1bc6a6eaa25339561ab32b1611c4c6e013a8a0c412525224725c8640cb674550c94303c38d8df5bb50a2363b3d77d67a67928d64dfa083517}
\pessHexLine{c76516c1187ad81d57d7055390609ceaf122f141e39e028378b5c46554723c52891f0e1f8db691502a4a3ed38fc9e7fa5bec9619a983d519a94265a4a4e6f2f416aabbb3ad00b294d570087be1d170ffd1c1a383bd8d85d600a64eb79d564e6d4bf1b1a6569e44358e4dd17c545d193b6bf564e77d3dafa7f0bf50ec0c36671bdac5a53553d01f25d1a0f461930d345c45c4955530ae82dd1db556b6de70312d}
\pessHexLine{2782ab97c9b166b4daa0bb0b53db225edfc89a6d11aaaf85d1bb80f2ad98e9128977357e5b360db7c2ef7fd5c0fde0a704ee05268f61e92478af973044c9c5080d2e185b515cc19c589c1faa52059c546c1e2da2aec503ec48bf9a878d931b840c183abea75e4fd99e28a1c0c5038ede9f8bcb324915038045ba0e92c1b4a1b1e2e2e812734c581d782e7f937d134a47bef440a7af12aa0ac19f808a6ca6f0ae}
\pessHexLine{ea404c3ad85e4c19fcc9fbfe609e6640cbc8eef56411233ba2f2bd5eef12444ad8ef576fd9313b61df00d36f2052f9353bfb32087e91258b947d73cece8e104d60c3e7efe01a289ec99086bd85bb2f619f8069bba10bb3e9db4ad313b3e949ade9c9395656de65581759292efc2c57858c701924735684fef7bc10e582c43ba8ca0456053e6ed8770eecd282027c52525175346077efe9c84e502f43bb230cea}
\pessHexLine{04c2853de8174721c9c8cb6e06e3340a0b2645238d391632428f6fd887dfff0768d19f418b041b92ca38c182448308626f2f83918e55cc88da70da8c1c454671dc88061d75144ee30c02aff0ca13f1b1a660398ec7be389050bffb74eb5475c0cc6225303d819d3bd6b9b7caadb7aa93a876ad757c2bf3c33b5d8357b9c0478c84a9a20f235005a8b6b75743f7a7d50a8bd72da18e506d39c4a19732e72db67c}
\pessHexLine{0bb238c12f271aac88adf31a7dd96b331e7b4872b823d2c49a8ebb48539ea17ba67f74e07ec284403431d87dcd756a5893a659428a629965f04ccb5946c3ef0461e7b5a06530fbda1ed694a6409e66bc3679a4a4b2954b7d1c2a183e6d49d7c34f6451da26abfbf7373b51386d766a63c9288c3b658abf7278aa28c6f0eeb5e27088759e189abd16a679a74524773022684b9f5bd4d4b0f1e9229f117b86a906}
\pessHexLine{0f5854abd214a4a11938a392143126530452271fe1d4942bec8bc554fdabb014e6ba67caad7d6e2b3a9663f78d698c4fab9330029a884f0b5a3a7248387de5d4c72685d3f10a0a630b85d35a446b41cab2ee67b5fdd12ea0618734f054bbd1a7827180dada732a5fe5abe700800d7e010642584855180fbe965ff2ec864dc3382c34a2351f11987a618405dde256c8f38ab7ca1671e72c64cd8f28c7f092dcc2}
\pessHexLine{17b73b04b75b7c4b45f49a2e00e66509815e365295fbf71f3ddcdb3ff87c381ceeed6f9aaab4d7d13d0b0b72f4035f9425967d054fa2e3d7308c462f8e0918400ca2ff892880b613cfbc2034c4e50f4298e635fc8d92ab316c489d28f8f0a7ffb55247582e4670978ee1cabdcc970cf6e14fff27c571b4541c398f0506b2cb845de746f72abbb887494bf2db4a448e21d1558bb357308b02c05440ad32049c82}
\pessHexLine{9645ece9cfd911f1f30d20440045d779e90c394600d739dc8e2f40a50cb7a4cb0b574ccf155dcda2439f6ebb11af17330a233cac6338db805d262a9321bb2dc853b5c2814cf670d665f28f54aabebf37d56fb97d2d5ade8a316d4f595812a056ce6812ee64115cf0f518dc7423c164fcc115ac50181f851761b9f4f818565d836a83182720aa70950ae71a090174828d62f281a15d0decdf3963af8c0e6c6920}
\pessHexLine{b895939bd3329eea30be0a4bba94bdacfde447bdaa45c61d1ad61b08200cd4e614ee68dd13218b5f12a721aa305715ea9eaa2d570b1d448a7679da162cff43b4feb5cc899c57591f4309375d37d59e71c435470e0d943c9f8431b4adb001c20775afb041ffc4c46f97d2e9eb190b766b2194b6c865f0b4b64eb7855940d81e65e1338f6b391af72ac9beefe065a0b936fe08baabfe46c49b2b2abf745a9f3935}
\pessHexLine{d9c8e0a54ad3426b87fc8cb47bcaa4a8e76274c0a49c8389f3a56159c9a30e7154f2ca00f704e9c7ab9e5f02368804f4af57843d2923bad23e4a5b28b2cab20e5a8919877880887195bc500771e91b9185aaebf228bb63067916d66f9f18ed508ab6ead46fd838f5d38a270ac86cbad716d33edce271a50c6abb8dcfea4f08d835a49e2e8049f65bd60ea22e2fea28007516e01017cdc0de66e0cbf383ad9454}
\pessHexLine{1865799b873d8df5d84a027f8314be25898ffab92bb798c8e16b4b474afe783b4164a7e5ff840bdf6f629d15d3a6a6e2d1d1d6e3406154106ad2b71ffed2489528ab2397a3a4e415c9bce594a97aac44573a49432747926eb71352c5990c4c14fe684feb48c5a8276868a397e71b87377e14fae6f9c63bf534efd94bfe2fc0267b67167b7901a6625c4cf3b8c0df3cc4631e2740448fd5ddf42cbc233e2b3084}
\pessHexLine{307f3e7815e169e5bb7edf5a15d639a96259733191c1770019c99409966cd9161ca0c29bec2ae7f6fc1aab7f647f64f1c31ffe87fab5c4608e8d96b7b898f31800a94c3f4972d658aa3afc0b4e9857b2dfaf1ce5e2ae19e3465b87fd6af5d98b16d86663828ed234e3a2ff611959528f131e2c4893063ecc37f322e2caf530a647459f79d1b457266d472dcc47e1b438e6973cd29c3780ec1231e9a7b9b36964}
\pessHexLine{b8743c1b34567b09bfcbd6a5c15a7f8df5932978155c89379260e24a813e64923805e5df65ffe88a7c532314aeab95115a2a19b8b0b8e7bdaa595ca62295a3e2331b085d639a629f8a83f21a29f9b203b5076787167322cc9e7c747e4bc664d941a13004f2f50f6becdf75766e6dd33a6becd9caa6efbc096ad566f42681c60b3ad6b09c4bdedcd16f5a15365a6fcbdafdf8d29ecb77a7258b71a855e0535b80}
\pessHexLine{e64497f0f2314471845516e8cc96af51abf7304315eb06474c79684dc8417486ed76578f5bbeff418794a8708f0de573e4369771907163ad59a9076c88614d84ce80899825783a4afb661a31af1cff7dd1e188f6a8d9c93a2f3c7ad71c411faa4eb171643e0015507ade04e3e68615b1cc4864360498dfb9a5ecfaf5f26a56cb8ee8a3dc27a57fe9cb9574ca89498cebf61befc12973909722017989e4f14ff5}
\pessHexLine{dcd38015d573d8ce364899ca5b9bc806e732cb470e9d9484565df8c7327117d25a55d7c37c246f6d935f3918b1143834762b447f2f9aaf2bba1dec70d68793fd327c85d80879c7723af19e24211f5cfd9e511720724fd0f6c3bfff373ec99fc4973c933f09a331645f3cf9b9a8edd567ce895a309ff86106fb1012722fc3e2277a975aeecdf95df56e3a02224f143aa177ace564d07a38637e0d91a21f16585d}
\pessHexLine{0024d84c2c897a2b9b1616e3319e960796ca2ac1ce897962fd71504fcb91767715ff6943b3a5390c2d34a57a6b9d866f00a3cc17b77d24b058497c9885b31f0fc2d5315c4ae720d6f8be226ffcbf7a204325f446f945af15496d0b56df0e543b66b1135b65b7f014878e49b148544b00750d643518e2c7a8fa507c7b858e630b74ea5aac7796c5a5d5d4b9f74934538eda707aad09a87af20917a0b4dc0dbbdd}
\pessHexLine{1785432a2585df6dafa3fc7f504b03041400000008000000210015879aad830900002924000022000000757073747265616d2f504553532f446972656374426974426f756e64732e6c65616ecd5a4b6fe54815defb571c56d8ddb73d991e56810093f4b4184d0b5a1d441651b07cedf275257ee147df2404090984c20e905a2c67d312f00bd8c33fc92fe19c5365bbfcb88f8419c44dd2d776559df7f9ead471}
\pessHexLine{a779d824c2b28a6699c800645ae4650d6fbf383d755fc95204f5b1acdff9d9d5dc84933c2dfca03ecbcbf06d294219f8b57827aabc29035159d68fcfc5759157e202f4da0ac9c93cb3ac4f5e7c074ee5ad003f0b216b5251e2da049679938515447909752c2091b528f171c872bca8845f063154729589107028ad5c78f18965657e2a2a14448cc43e667296951722832ac0af108ee5ea670552adf3b2520327}
\pessHexLine{7e59de9ce4a500adce717e7d5a206ff84a9499484eebb209ea86c79bac96d90a497f1e86b296ef07cf7891a6d93f3d2e65b8eae7b5e681a171ad4ad45e5e907520f5afdf89e09528ea18be777070301afb099aa15e0abfaee0b303fe58165a0b1548d1522b597b295ed94599af4a3f854378abae1cb02ff1ee954ca1689f1caa15ed03b88487fbfbeeeef0c8027823abda5d89fa8b44a44cd91bb35bcb1025dd}
\pessHexLine{93215204281274d6995a3612c081873f7e0445b297039637b8505ca3779440159a32111efe560d2a1b351978f873f443f8a95fbbb7a2cc710c3c07a52586362f4a4903bf70d3a28487afff3ee2bc30ac673c2ca3e4e1eb7f3863a51391ad1ea9f544555713218df5538c87eaff54ef201751240329b2daf39715aa4e5eac50576202f6719e27f0efbfc2c3ef3f3a688425f238c49b0fadfa770601d06b71d21d}
\pessHexLine{ab6f1b21d1d1254a9d116416368c1eedf85ad6313ebf834c2664800a9109ce0d260b23ce2e7866906715f8500a9457c6b8880503887dcce4b84096f641cb97a4f2dd976ee6d79fa3b628c697594d77277e557b599e6562a5addc122827040cad98e9762ae51aceab385f0ff2c387c3435eecc09129d0f309f1a8cc5372db82632120067e185e68e26c9e3c4b6e0636ea4609bb3c1955fafe5fffd4512763b72e}
\pessHexLine{7d349bbdbc813c152bdfe9a7104d5f131de8c5225e4043e10a18ac288797475a5faf94abb84673f5847097203895f5cd7cbce9b8d471b74fcaed88bf29ecf4a138029f360c91883dce01cc3dc7b00f9bcc4bf3d023eb0fe0b1e7d46b8829ec996832af9b068f87fb3fc348cbc54648a158d986282a5e85ce5d378f5e670a4c461c28aff6e0e122ba284a1ad15a3e007e516074f098b8ae3dbd91584600c13932}
\pessHexLine{5c74e2f29e7dd14e90595de628558cbf5766249fb354348fb2e6e10f7fd2f88826256d16a81d0f46496fefa849929f53d9b00dbd0fc9107a5e174ead5edbad6aa458476261dac58b12bfae45a61fa2d5b4b003d92f34299f32154b2b89e92434b1d74dc620e80658ab78a188da249bc69296ae579fd36ea7feb69ca4520c57c354b27b529d1124e0b4bdb734725a4fe409465a00f97ca235d94e85dc6b9961dd}
\pessHexLine{c4f3d56ec97b481b4d78131aee9a9ad5323091b71a5c842a0acb88db91772ef458b3c4dcbfb4fa50dd300fc74cb41bccf17429fc6b05401f7e83698857a814a4a8f95f943718f6f8195e8b2469bd6407ea4acffca820dba69219074eb98046b79c743ca982778931799b7093a7522d38920b42341f710ada58a0992e6f45941dfc1d721df9373554faa1bcc6a1c14302e71f301d7ca4d3fae1fe77b0d4fae0c8}
\pessHexLine{42cd5c0bde2c8e2080a5fb1e0f0333c936c992aeeae174021f379b1a97e4cbda47e258022ddbfa86c8f198daed70883750fe67e9caea0d5611dde43924d17e9acda47decad3c33b4f9147fa6b6a604434bd53785c0adbe0cc1fe322b1a3abbf48b5adb1a7ed87399e9a5b9346e29df193edabe7bee444872d728f3b738b0ccd70bfaee0a5504fcdaf4673f352e702cc4bf25bb325eeb691b32ceeb7e980e0155}
\pessHexLine{4761cd5b8a88642688f28fbc05d05fbc54350095def6e078d06f9a8b8df54c7ff6e200a7389b1457455e34681b44284ffcca23c769dcd7b9631cc4b920544142c0d7af44d4e610e8719def3d5d7b897ee0f21b1040d17eb200739bd6b654dbb6693d1dfc366e73f3f9f8129e3d3527f75cfa6de56577003a82ad3d1d972d62f894437ee45632d126d7ea8c9a0b274af2a293251cc9a2a34ab3d754f70e2814c9}
\pessHexLine{ea4f69737d10e54555d8bc63aa336a39b4873dd2d100db693e82249f418090c7de2be13d32e3657b404114d302d97b65eb78b5022603c127f5db370ce17dfdc58ba7559889f1b85fc7a5ff54946f71bea3b2562790ae2ab0316cd0169fe2914b5dbdfcd660df281fffc70aca4e413955d0a6a6020ac7fd25e3d83babb8749c36d876e92fc1be82e7ca08ce60f3d331d31f9719ba7fe1278d508d006e01b7fda7}
\pessHexLine{1dc07e06e5603b88d7747bffdb1eec6b15c933d079a6e1b2eb246ce2f59e645384a0d48b559f5adbe7199c7527a9495f4bad9b6f6b6de56834b7589b0dfd2d6e3fa1de3ca7ef0cd23aaf124904aeeb0c16f0391ee97067e016e25b920709dc8e57e791ea0ce3146748a2fe2eeaab4caa8c538e6c6ab40ae8d364519e845b9da908752bc69d2ba377a523dfe8350c64f389b78d91c4ed298a71534e8c99ed6e66}
\pessHexLine{2b974e97088a08d162b5e3d831fa15fe0e17aa9e1d91481bcc51bac0a368da9eee637f78f6309260ae1a2a479dafed8accf43b3a37cd1519cf605a4b7c18d712dc319d64ec0ca76161829c55b831e253f76972d46ad9d20c8429fa71ba8ec9e86ca171a93363352a2c77d871beaa7ca4753717914f3232b521c77655403fb4dbb4701e701f984fc7b042c6691f934213c392a29bbe54fb76ec377bda5e1aaa6b}
\pessHexLine{343eb180dd61f9693f979a05d723cbb72fecf4bb37b7a5cb9d057b6bbfd7816b6d7d9abb23a4352a6d628733023f0958268f8952b376c9bb8a6e43a1795742b535ee6404d76e8de8818470161a25831dbd695c590938b86b4b4068e9127af52dae36184692789b44d97e28e8dbb773bd34faa87eda120b855daf11f6a882ac29527b70847f2ccfa85d9688a8fe4adc3c36750715006e6f402ddd97f04bca463b}
\pessHexLine{a6f12b15144317c8bee76d5393ed4dbe7e4513aaf943828e4e3b92d72254af9287b987ac63ee95b212907024b6c5b93de8844f5ad0cfe6f1e2397ceaec0ae32066d7dfad4446efd5df207bad69dbff3415b13766d7d5d6dcc2dacf8184d04f2598d72790c1783e67262f3828592ef1b02b559acc0a8b136ce6472f57da0d9f1386171fb58b9fae4f4b5f3aff65224e5fe0d88ff7e6d3b25477bd37646977e81e}
\pessHexLine{bc899d2291f16e73cb7bb2f6b3e72bb1de698c15b61241a7f7e8bc1187e666a553667ecbd2db1516a7454e64a2994dab7da989e21f6ce8a9902f9c319ed9832daccfeeab3e54f69673f7d68ad0b4ebb8d58e6bc5ab2608d0688eb307aaf20bb88bef634594ad2c4b64e1fc7fa3f90f504b0304140000000800000021001dc28a8198080000f321000020000000757073747265616d2f504553532f4469726563}
\pessHexLine{7442697452616e6b2e6c65616ecd5acb8edcc615ddf75754160648b9454d26c8c6d004914612625849044d102f840ec1268bcdeae64bc5a2d49320ab0486bdca0b4196de78917c41f6c99fcc97e4dcaae2b3d9af91027800b7bb8bc5aafb38f7de73af9d15519df2d9acac97a90899c8ca422af6eaf9cd8d775dd4b912f9eaa95037652ad4d49e1bb1ca79841dd745212391078a7f892fd3c7656510aad76295}
\pessHexLine{a8d741be99cd7efa866fcba2e20b66b7573c54a2c867b3470f7fc09e6f716928142b032199c41b150bf28855fa4ab614ea6110454289779c6df86dc5e24232957016f1bcc2a790380d4706324c3cf6f0d16c960719af200337023dd33b20bb91a62879ceaa10ff8ad853b1fa65c965a00a599907d78194b7d785e4cceaf1b4d86aabb02fb8cc797aa3641daa5a3f6fcdf6a4916f6ccafec25329a2153c5071e5}
\pessHexLine{1725e9cfb260fb9a87cf78a912f6a38b8b8bd1b39f4127b5e481aad8e58f2fe86f368b78cce23a4d4917e694b258c920639f4d49e3bd324f5df6d98ce1eff3bcac491dd6bc75f7cd1fd80b9133071feab6e45e18c88839e37d2e0eb8c2094e2cf257027b9fbfadc53be6e45886bf22d1dbe92938b0d25baf8b7c25216251d669402af9fcadaf6f68771b75c8ef67a9e308ec7826b2f620e62458b9fbe3df1b55}
\pessHexLine{777460fffd07d38864ce50622658e29225f47bec147b1c3eab3196a3ade4e159642dd1baad137b1c2b9ed476983ad658564b497ec0b18d27268cde57c0271198cf7cd7ab6eb30c4647f000e0596b783faed4c730be317d8d5f679adf3aad0542f3161eb2daf5de05297bc4864e3970da9575e58ec159edfdd09c06e02e6fb12d0910b409729386321de9f7f04aebe31bcc6f7a6422be7f350e0c93205f7178ff}
\pessHexLine{64cf42a84b23d4a7330bc0d3d47c704041973deaf07ca2d5988f57e47bf6e61781f29071fdac4efd48bcf3531e2bc28f36d49cd1635a463417b19f2a76aeaea27aa916b8abc8f82a98406385e4ff3d47e327f740e33d10d1c0f47b83aa4fee87aa0afca087ab223228c2970f45912e20217112f6bbcc38fef7cc89f08d12394adc577f3575c1914d8570d6cd53d72ce9d847822953a20c115bc3bdf8ec90d918}
\pessHexLine{c437179d8ccded04f6ecfd03c81ac0d9c3c7f966c71b5be3d7356c8b1bd653098dd3ef904ac113b9a2237216b3ab9fe09bddef8e8ab9ae0c7e5096e9adf9c42d7ddc8d4affb6c9c9ceddd77f621b6bcf352dce878c409722c0a4522f9f630339cd4bc1e35cb701d370fb5a4386050a4ad874f473b1e5d16bda8562ca634abe286820618b761bdf0238f4b58383a6a8bfe232ab8e01a3070787a7690b93d0a2c3}
\pessHexLine{ecfcae71d34b8162b9870e7b74a1a9ffb4cd2be217b9313f58acbd86ae802beebefd678bb7b9f9c01e63c1b0f97af7edbf7ae57aa4978f0d35ff68da750162f4dca7a2b9d5191b99c286ce0f5dc45293f31a0a6dd9b007b57ead5fd73bed21785592df1b08eb6451e4c0e09b8332ccc706991ba36741e993e1edcfaacecccf835ad101cdb1fba4b6172e5ac011b4e9f83a37e590be4b8a9899a51ff03bf95ac4}
\pessHexLine{64dd9d0403dec62bba06bbe0e39cfc0ecba0a7b970c9421dd937263e99ed9f8a516704d2516282e85d62eab97a9ca2d6409e585103d70631623c5fa1a98187791ca3bbe3b9dadd853f2f06d7523c37ba6a06769eb29304603384f2c73507bc29d8633c353edb318ea95f64a1c98ab86ef8c03d6da65fd72881205404c4870a32ba43b4923c449eeec1f8805c02fb36ec53b6745d23db9b45dfb74d06d301e6db}
\pessHexLine{654855bcaf1ab43a479de49e9ba3e8f846064a4ae642ca0f4629fc22b58e1ec22474416c0f33d4b1e4d4e6222b412f1d0d57680ffe99b31775aec7225e8804e4231e16430ad2cffa1fc8414e4af15de639ce46ae6834d32db6a6a202de9e331f02e048bea6136d56a5946b6809526ec5cd26cd6f988c533c041d9505a221215047bd0a32615323d464319d8fa85e97ea1d9dbbbf3012b5656c273a3b46664a80}
\pessHexLine{f9a9598feed1d14b351d240ef197705d3448889a88756eef12e2b97e3f94168d6c09354a093c77c97ea3033da1e71b76f7cd776c5f4ab02178b4793a82ac5e9eef37571bf7fc5e495afcd937f5940a7cd14cdf068733289c6c5c4f5f0e4f2225f451dac974164c1743c63289374ba37dd87ac5732e83d41a505bb979a5a7d7ac6f845df674386377d30f2a61a7e56d821e9316b7751e17693410f5acf85bdefa}
\pessHexLine{20fcbcc22f42a12e9658fecfbffb86c2b339c8e7df240795e79fab5d3a6710bf3014c45870af457cdd664e43c7683c859df361b66e3a5a8399e9bb88036e8cdca61da39091b6697b3c6e785a1076fb7fab3b521a1d965caadbb65293f9028b545dd8e72c2f149a676aa1611ed81440c022d70b8a1616acae902470a8210e07b2198d789c449e95a9b45b3b87a3f1349c445f461eaf9728eb7d05acff2174c5d3}
\pessHexLine{d81771ecc70128c3196868d4e83adc43c070f761c2dfef6d0446ab812ef61aae09c43a98d9ec3c028b35450e1d7fa43ddbeeaeb53389bbafff426d61d7353c40619d1a4bd8fb3e0e293850e2fb7a4dcc296cba694ba0bb33bf9a9c227483c7c16333875874f9a877fb59e9a8b9bc9d953cf890b1454fdcfd83899636e829579d42b82cd349aa6b73488f2fb9ae034730227a2d7c72688a3563a62778dcf40417}
\pessHexLine{538d42020334981266430b312b1f44430c1e1f9d4c4a6609bd8d390a8e2752a824e34a841e1d3b3920590f8622fde625b2edca9c8d177b6bad2ded83e1e4a455e8b499c9b4c13be213f5a9ceb49e40a4add59d31ed6b7baa4e3445676c0ad8a3241cd9949589e1c961c1e69d514e999becf7a6d726e6b343724fa98e0e15e78199c8027e2f228fd4e37d31d90dd8b2a540f1942724ee298c98fc4933b697c5fb}
\pessHexLine{677475e7f43de8e9a7d4885a7f2d81d631d52a4a9349af463bd3de6cffff84c101391e06d0deac4c7befbefa731f0434f18f002829968b7bd2c8b4d0b4e2b1a6156d49b6b6da898e39bdb0d861266f4fa626fb0f3e425a1a762251789b5b0ca34b5a226ccc6affdb57efeac3ea10f7788bfb5b4ee85d7a9764a84480737050b389ffd3e17f504b03041400000008000000210093cb7629750d00008a3f000026}
\pessHexLine{000000757073747265616d2f504553532f446972656374436c6173736963616c436f73742e6c65616eed5b4b6fe4c611becfafa89c426a295a8fb5e1682d23fb44826ce2cd6e601f047940913dc3d670c8593eb41c23c720708e0960e49a8381fc84dc937fb2bf2455ddcd66f3391c49bb41000bf68e447657577ff5aeee59274111b1d96c535c45dc07bede24690eaf9ebf79e33ee329f3f36f923478c3d65e}
\pessHexLine{9c733feb1bf682972c7895b280fb5ece9e97cc2f729ec4c3149ff0fc4952c441369bfdf282959b246397a04667f89e26cf3e39fc19485a2c003ff2b20cc947b0625b077c6f9317b8e0215243ee6093b28d977a34d1012f0e2010eb00bdbe61e916fc24cb33170e3f99cd626fcdb28de73393a3a715fda73870364b362c86ccc78f009ef0e5571b86c49334932f9e7a69ba7d9aa40c9e266ba4849b29df6c229e}
\pessHexLine{e3df05a2142f71838f8380e7fc8699cf3a839ea43c583245553d7ecdb2a448913d8dd56b2f5e4107b98ce5f364435b86b557be66fe33b6c94378787474d47af72be6a5f915f3f20c4e8fc40fa17b088f11473fc42d463ccb2162f112e7f30c02e6a76ccd6204de812c01a620648b05f7393e873cf5f05986e208bd6ce6277196a37ac0bb245d016205373ce324b64d84380bd803b630293c2e4a388397b4aef5}
\pessHexLine{244922f8cfdfe1fd9f7eb4e1fd9fff86bffcd0fafc51beff6106f047b8b874608effc1f997601d39706c8bc71e9c9da1c0b3dca1ad387085509f7f89afe8872fc4df5fd02b388463c84316ab77800f5155e0ecbccd2151034b4db189829e62a5eeb103a97b020fe0d4568f5994b16aa9f3c6526079ee898323e518621b67cdf015aad1bab5ee3c29f24d812b0bf8b25ea06cb068953342c58633c180d5625f4d}
\pessHexLine{971fae922fceb2dd6368ecb51a29289ec3d516c9f138288425562fdff13c1440c73c22e8d34524fe24e923f8022b1ed6906768f790c4d1162e9a7c39e6d28ed89b626e4eb41cf89d97bb5e10ccb3e26aee7bb1cfa2cb8a2619d09c2f32f8e2d1976285b9174583380a7dfc70289ec0fbbffc08a770d07af900853e194601530ba1cbdb027b372c2551fa2b59b3a5376b1bed37c83af9c77d20358c1731990ddb}
\pessHexLine{da10ccb3a6ad35def75bd07d988fde6a6d19bbaca6df86eb31fdbcde59457b39959af97054334374e110f6702ebd78cd37801f7af192ed65192d49097ee648cad02c1cf9b517156caa5a618c491b8a351a258eba1182451121e040591b9356c70e378a19b92a4d2d8d297e0bb7f62cc5ec039a58450752637c82f1a17473346a8ce582ae880f3ebe13a1e1a8d2745ffcfbd0d0f18ac5890a6e70de529f097b15}
\pessHexLine{daae18afb21c95c0b8d57431d25a14b18ab57dc6a18120bdb089938e63242ada2b7ec7d2a4768b6d469d415ea4cbcc0adf17f406fc65975ed76f383879781d075ef018d32b372bd6f394cc624e8b5ef648698a69df5146d2cee98f03b0faccfd537b201aed01fa08b4d287b48da1e141fa2c61442255748a231e7b2931287c45c097dc8c3f69b24cbd3542f64afe86505ee35fcff81a36fa49391e8502625b10}
\pessHexLine{aee6c0b57a7545af06ca1a97c57e12d472092ab44b35f9666cb240a59e0b57ee3145b81b8a7057c2e26fc4bfd7ee8d47de2aa8657962b802c176ed07f684436a5813530d81b27db9c48b2256d94bfd5a6b9321c6062d677cf7dacec601d6c31a8c5c2a7d60999f7251e1bce1dfb15e08ce94b8f54b593969446a64abf73cd76f096f03ee7ab93956ab03cb496b6cb3a687126a50c48b240ada831e5571b1295f}
\pessHexLine{e541ee5bba92cfe323f417a3ccea2461b353a315ab2d6b92f66e4d34a4ce6c6d58b63012c9cb35f172edf2ec65ae9f45da92e76a8a69d0fbaba95240da13f9a37e99359399882df2dfb0edb88be21da9ad2aa95951f35d95da0c392f74b329a7b8720e14805bfa507968cc35aeb1e8e532c71852095c5b89aa2a60afd1fed5a46e96d61413b7e1085644831bc5adc8b8acf7dfff15ae1db02a6651a4e8e6f463}
\pessHexLine{f3b9aca345b432dc9c4275d4d175410da18255ea5f88592e66bae768a0dfc28a06d0fb95b082ce6eaad2424ae465f2ee190d40934fbd8097f52a1c426d6b6de16b6ab848448e5c7a546b41fa269b40f510e216390c57b4b4a00391b63f957963260b4b16b3d48b5ee218c575db391353d660b2b66ae4efdd8d23f882d7a6c5b4b6e6986c906d789b0d0e3372222c3b97a96a0e70946f82ca140a331ca8372fcc}
\pessHexLine{58e6b4935c59c1528232c7325679ff942fc3bb595bfa81ac8da3b55defb0b6f46ed686721c525a3814ea9d7e0853ac30ffdfd822c9eb3571306a871dbd300d31ddc3102b42aa34ecb744c5cf90294a9606cd719710a59eb58aaaae36a04e63b248c69b768db78d87d360fd63986f5f5da4b81fc96eba6ad4ad93943a9193a6c7e3fa33545375f1ec29af4613a56f5191bb1d95560d38b68a9e170c2631bc9988}
\pessHexLine{b59351356c3051012f878359a3a46ac7d77d44d1b2e7c9a1b4dfdd4e08a05a0e9f8dcae1b42f691dc64a81ce69bb3b0a84bb66f5d562d95b5c6b88d0d8224ac92812466c9eb168819b7987fabca5b31a1e305bf4d6d42ab421e1d79ba09397df371fbcd78cb08e2cb8d7aa27368efc01583bad8f486ad1a39ff6225f119f0b50098a79178b7de9d24fc75b92348ab57edf7098ad2ebb7ef2ef7f294185b5c1cb}
\pessHexLine{86495300b5f6f4cdebf7a6b5ddd41208573d94b4ff7e64b8850ab573fc5feab56c082170975abdd69526ae8b88f64f1fa98c84d320259b33e329f5a7aaee708f8bd279c76d7cd458a2372565f8c9f5dca7ebd92b39fe78e9f14f7e69b25f4aefec97268ac72285a333cb885cc4dcfebf746154aae25c6ab96b8555e700e6e155e36a8338b23ad64756255d6a28337aaa4faada24cbec11b5ff0ec03826357bc5}
\pessHexLine{6abc2edccacce0c2563ea84551d64965e6d2ab9ee383b279020f172d1297dde5a5ff9eb6f88928100f8881d133f59d6cb44fb3532f5e8d770d46fb703fdcb2334023377db2b3c4897db27811cb8acfc3f968c7aafd4fb72ccc6a975aa9b1eb7b59fef2b9ea81223ee061f927a3d906c576001195f49bc631c2e9942680d903e894ff08dc68e9bf2bc56f205f0d52f578ece50555a574cfa95ddf477dc70d2631}
\pessHexLine{a7a5e0ea16043d9c13b08e49de81df52e9ff9ad6c0216cc1cbb99a4efe81eadee69687b38edb6e5866149fef55537ec44c6152ee3212e8e93a4ca5750ff78ca93477e761cdc3db44d5fd29df32ae0a7ccc130af96346afc1e8b453c149199b977c48c1ebc0c686c5726288e5b8e1186c7dce3f45a00642a3bda30e381502e93bb808c571bd11296ff0d3bb8ad82dba8af5d45bb5168df9b9f8388337499ab3e0}
\pessHexLine{191721c64bb7ee2b71bb9405e8ad478f036c79adf20f28873c4c19830567116a5acade169ce6a3c0bdea6aeadb822e552259b82a7894a3dc7de6c0224dd6c03c3f9c797e5e20e629cb3d1ed31d4deafbbfe379ccb2cc85c718eca224d964e2b6ab9f6cc86f1331cc49d2250bf49dcbb59733dc6044eee00cbec695931475a4ee71cb0f1bc4eeddc0cb3d37a3c123814e5231a2d6b58a5a6d1a46f45bb12d4d1d}
\pessHexLine{6bf4d4b32fae2f5533535dd0a1c080b37b5d6aff34cbc21529ba755e03770421f7d876882d1127c50399388948a976ebaebd0d2962e02ec80eb56df56cd6a910a26544f824c3690d3202aa219839cddcca43dd1eca3aa298b26cb6adc50c8ca5b8b6b6666bf2715303a27ec4b4231b0bd59d89765fec3676212ed3b84b963f8fd87abee018ab956e55cf10ffce3311d4956e348e077b36e998890b26a53cf6a3}
\pessHexLine{224057b942ffd42b0b11f0cf26807da243dbe9c98eee40470f6ed32f38391d29e1bfdd71f940f62804b754f860094fb18c3e54e183ae497868db2cedfbe37d9ff26b9ddbcbc065e56d4d336bbbb24f23a568c34a75f9ae56cd839db917ad3229c7e875031f8083bbe422f27244a3d16fca241cf2bb3581b472bdcdd9c3d3c6921dad520bc4ef5e90fad4d0879d96281931fb05c32d011171db1a162e9adeace5}
\pessHexLine{c02ee9b025cceee0f1aa8caed54750df64a90bc702f1fb758c5eed4952d78718b4779e927e25bf1762f54d6e3fb33b6940a902f9d0d599558fed5bfa1b2f49e9e689a8fe0b57743844745724475bb1857ba2748ca62c28851f634384be9749b22a3660f57c8d4948b42f6054de1d79c224af1449041c0a1e6b8ed13d2601130c588215f7d8e571c04a912fd447b70d13b16df70a07c9d7a2b6df19a0e53a586a}
\pessHexLine{3ab47fbb5afecacb44042975f652fd2299a1df3e9b52f07c8e045139fd50efa8fe76421233c123fde2882565472a43eb866df302f5f69e9462abaf4af30569085af63f70adf7dfff139424cec55aaefa528de0c52a28cddbaa966ecd2eee4f8c355b61ca8a7423e3d64664b5ed715095a030af523f63e8bf1f47cb842c7b2d15d3adbecdf65ad27ce5f174a76e000f2afabd0d92267bce986874dfa47dc5a32f}
\pessHexLine{9f12fb9860759a689ff19171cdd95be36edd645c7e5f208d62adae553cf67d2a87442d85c40203011ea815a483bf913724bb0eee6cb719de880b1b257da50bb59432e631252e45e49655b0c14f787359dda268f62cab38b25b3ebd2089ef438acd3a406b74745d76b03e92a69f18c1f8b38793a2bbd50ab16e942c4f44f711fff9452b532e77b899668a321278ccd4a671c2d81f748c546a8af2132589de6d63}
\pessHexLine{8f2a62ef23cc92ff39d4df419910646d13a249b509f56bd4b32abaecbc766d36c01a232fcd2b311fabed89d9d6ad4f484fa79f90963fa72ddd8f544d5b1bcda4a7e1a0deb7ccbde1552b07361307708de775d68f6f52465fb29e738cdd219bd595c4f6ced6ab320445ee5ec0dcb6a0bc1730a11f9d19c30470f06be7ff05504b0304140000000800000021000188b28598050000ca1000002600000075707374}
\pessHexLine{7265616d2f504553532f4469726563744879627269644261636b656e642e6c65616ed557cd6edb4610bef329a6a7928dbc719ca06803b86864bb48d034b1a504316a38c28a1c891b935c66b9b4ac06b9f5d27b8b1e73e9a17d8edefb107e92ceee92142d51349a1e8a26802c2d67e69b9f6f6687a98cca043d2f2fa7890841a4b9541a8e8fc66376281486faf172aa4434c242962ac462bbe041c28b42843c39}
\pessHexLine{9085ee1273968eae302cb59099e77d7d8657b92cf01c2ae982ccd82777773e81314f71271685966a09b1d505ac9541ce40c7081166057d5a0760aa7816c603280b91cd41e80278a84b9e40c6b5b844c81546e4a046063b773d2f238022e7216e863be4e1056691e7c91c3338e04a2d0fa44238902929e8a1bc1ae789d0f4bbcc34810d857e1445c2a2b4ce6e0ad53974461d1c098d7876016df0317215c6d099}
\pessHexLine{7e584fa2b365b23014d59747c95c2aa1e3f4295f785e817a22739bb3945f8d303cc45cc7f060777777edd963c2d553e494b7fbbbf69fe75d7225f83441f07325e78aa7f0b02b6876ec9e06e00b92381429e4cd490c177476fde32f41cb5c1cd3590cfbb007afe1c24819a10bb8fee937f02331a7bcd58822600966731db7f4cf9ec90cd35c2fc11f8979acc1573c12572b54017170dec2d3f6cf4318131d313a}
\pessHexLine{1496685c2dc973cc391103fca7727168808b4e6381e7453803aa89bc44b51c96d11cb58b0b1eee7b009f3f80cfa0a315588445a8844df358fc804d5cafe13edc812f48cb79c722ae392b48842572be47cfee05f4f1a503a65a95f9cbc2c4f0b2e07384458c0a0937acc19ee70579027e970f29b19e5291b4f1292a4ab8850ed81e5952a8b9c890d8164a1559637bc6bb5046eb5a54beb8d135cf59c8735daa95}
\pessHexLine{f21d3208b01698b1563369483422b93ac9558d6dd4d49b320ba9d74a573613ffdb92b26ee2f7df546c6a3261d39f50354e8dcb4f3252a30e6d3cfef357d8ca914a31328afd615692b2d446f685397a45811ec7bc4046a7044ac42930a1dc139bb6a78b0cbddb28da1aaddada353a5463ece81233ed2afdcc1e3ce6114fb98a5828545852e354e76e8e8c7096b8b1caa686dba741c0d098b0bc0849af2a15c01b}
\pessHexLine{539e2dbaaaf95ae19f52a53a4714bbe1e6f63c34b04d2e4f4a9ee932bd6920b2f432795f116a84dcd1f34dd372eb4eb4e4b6ba40116c60b7f4d69069ee935743e1724ff3726bae5a92a741dd8feb0eb6847ab9b2b52da32d7df7913d07ef3d8f6e54bae5d2868d93055d23229b4c1d2bfd925aee1fb517f5a80da173265528af08c3fceea95349f3c9de0cb7b5891b053d60938554177d4866f7d8a11bdf2515}
\pessHexLine{ead92d152d13b4004c4b91d0a2b1b4cb07d94e50018d2ada288e8c5f305358902f82d607edb96d852e6d235ced2085bbdc13be18c025cd632a135166003c8b9c4d72967053e48575a08ed8ae2c9b53d16d3e2ec7712a3369ae38ade87afbcefcf037ae3babfa2dd2bd39135718b90da5231f861b336d041d1389c763f8ebe766f45ac8b5658435dfc07feed60abf8b2eeb6764bc19e12786de37d718574ee642}
\pessHexLine{a5ca80df39e7c9c39139ef21a389c0e13ca1409ee1f7a8a443bcfef0bbeffad8518b295b17220fcf27b4a3c2c4fc0f58869f5e7ff8c3eb099da526afe01f2b91d2682e625666622695d9c6c0ff8696b41393cc5999553481fdaffa93c9b89669352bfd94e7d6d0e6c2c888533dcc76ec70908c98175416c1f922c90d907445100fed41690efe7ddfde0b821ae98c35b71ef827ab1d6700ecad9bbed5e6bb72b2}
\pessHexLine{67333aaf33e2bf5bbf4c57b6dfd73b42c0a8b932bb3e348bc476bf5b59327b5f3d161d0327b3442efeab8ef3ab579ddbea6c3403663c85fd2a51379bea288b5e48faa8daea56e780debe1c80736a9f8620192eb3994ca2fa05ac1782a40b7a1da471992ce1ec96fe19dcd20e031b5477134cf0eda0f70e70dbdaa04b3d9229ddb5c7f58ba221999a251b147016fe1f2470be6ea1c18dd9fa486bf34eb57a23fa}
\pessHexLine{384ea8455f79ebe4b79a69d04f9c2adbe79e47afe4dbdfd5ff06504b030414000000080000002100ea26ea5a400900002a2300002f000000757073747265616d2f504553532f4469726563744879627269644261636b656e645265736f75726365732e6c65616ee55a4f6fdcc615bfefa7989e4a5a3223ed5a8aeac240b392031769144b5b23060c951891b3cb91480e3d1c4ada04bd15057aeba1454f452e3d}
\pessHexLine{b49f20f7f4de0fe14fd2f76686e490cb5dadac203d3446bcbbc399f7fffdde7b436722ae52361a15d565ca23c2b34248455ebf9ccd82132e59a45e2d2f258fa734ba66793c1afdea1dbb2b44c92e883d51c21e2ef2d1e893a73f236f723e17322325cdd8d384974ac825b914551e97041e909c2a7ec348ac29c3512aa384d03c26226724a285aa248b615d5545409e7e321ae540a82c68c4d68a74ce4a51c988}
\pessHexLine{95a39128584e8ea994cb6321193916199c545371372b52aec8174ce62c3d1119e5b00d84523c5f4cb9fa2c8eb916cb593327ea859a87e1e00a31332ab84b8d4064405a627ebdbc635165cc06ca86a2c0ef24a377e72c3a61854ac8b3bdbdbddeb357c04b5d32aa4a3239d8c3ff46a398cdc92d8fe1805748b1903423cf87740b5e9ba73e3cfef087bf92e72f46848cf7c813e2d507a7c64df6971fa42c5f00dd}
\pessHexLine{9d7a05a8354f61f59a2d7b2be33ddf083407ab83b31f2a11d9df7b7674f0e921086554aacfff8e4c46239530706a661e8510820fa0bf4f3efce91f3da2c0ef7249aa7c2ed2d83cfa2511195bd09655ccca48726dff3065dbf303d312ebfce39496258f687a2c4a15380467fc1bd6c8b2463aa063e5db8698260047ac123754727af900b13d0e3b4e78d64400f112726dbce33be49204d612f2828cc131d7b80b}
\pessHexLine{375d6b25bc982f206f6a8ebc8e22e7fcbb53c8f5ac504be29df345a2882769ccef5aae9c24fe85c34fe98fe76406c0c4e213aee186ca2548ce0a8a78e1fd46dc9e20e3729098df7ad4200ec66da8699e6a3c32497ccee6a9c1b2e05293fa755e54881e8d3afffe1b592ff206272614c02529f0b771e4d742c65fe3d6a0a05c423017554a759a3796030befc151794bdef5cf9410016c977cf8e39f49216ec3ac}
\pessHexLine{4a2f0855c0a06195222bc4c01a8b1abc0952b11883eea198e3df709e4912c21fcf035b046575898609c9be1f2849f312a8fa6d186e32d7594573556533cdef98cba8e22ae079cceed0dc40a344480df91cbffff0fd60e6b90f562d0576610ac4455d539d6325942b281de912a20aa5873408bf61525c387b5c3e7aa197e4bad884b74262147bfad79b92751c714d20e621ca7524fa81de8bdeb638576f7d6236}
\pessHexLine{04315554cbd20b80b20d806e266714d4e23445f135f11e73cbb9211423a11e38d923dd6843a36088184fc3c75ce1e949b32bf939283d1983e80f812bc0e321fd3b886a9eb58e8d129a2f209befd1bfa7bab5f858b30b810cbb03ba604a1b9d3a6821015043fc903a3dfb6e00351d0c785f31b93476f69253d0bfbf1d797dce73b52c58105119af22810fa8776591d1c2bda7c96e8c1c72b529763c0fdd700575}
\pessHexLine{74dfc79f3da974e2629105de7558a54c9129feeac08e7df0161f3c08c2ec411d5d9188376862778a4ae1dedfe21226eaeb84962c8055605a622e2140003eafcfa52610a74d956e15d245be1fd767b0519b7ad68f1663e38644b3299c4b91adc3587328396de94fd626ce999338584d635455331c1f81c734570f0d174ab680de97c9d2c9cc2124190e62cd0d482667ad7d6e756dee2262b7d80c45f1b49b93ad}
\pessHexLine{dd101ecfdae46cf0097442050210be288d6a875dd5f49347a875d8512b42cc6de3c7900411b282030b238c1f98a9e1e50dcb9511eaf0e06062e44228d2bd2c64200c18b790aea1d91eeab1e323c5340c20185a516f40d446525becba921971491d14fb93fd67e3715fca6eb234b382d6b9529614045dbacc45069858530d810c6409041ec44212b9383f3c7d74655b0f4a28eac1f8d9f8e868c5a02e854799d3}
\pessHexLine{d2efd853ae155cd33b6734be4f6c98176c701a79db838f9216c9ba417a23875cef48d973fcc1b84e198dd26ead7db1898e15baa5e6b42b3511dd6a6dee5bdfb6a9df6d771d6bb45e8071cde0dd103dd97ced04c1dbb6d18449fa39f0321c4dec68f0047b02fccf113d89070814b388432a93697374e220be731086038bbab08621ef8a9aae57bd2faa35c364b2e784356261d79e05cc10884186ea2b1ad30c20}
\pessHexLine{24884cff5aafaf31b4ef070c99e92646770a1d75acf7b1851f261fead3e5c5809fb1f56a1264fb2172ba456718afaf709a6b5be4a0e5586d8f4c23f2f0ea028a881b86a964bf2da755bc606a4d0d3ffa45cf6f964bf7709f49c1956671851dd4f691b2f32808d5a39ff621318c01ee0ef71b38f56b73f771e64a678656c08145478347c2a396a5c6482b8816736b61eaa9e881bd6d7b8f631cf804bb65ddd7b6}
\pessHexLine{5961e7817b6361c71ad6fbb152b426487eea2069196fdb46b467bc4786c3ce96f5cb6f062d427200770ae198d8095b63e5aecd31f8bcd9b5d18adff12febcb5d5d162e9a20bad2d1bc63c17edb29c7667d23443bfb61986d2adf5e2ffc7c10c119ffccdd73889226a0bde91c924ce402ef9894e491fa127f782bf74d5ad62fd8123a4d7ec76273453c6073bcf49a2bdc683cef5b1e1f3f6bcec87ffed21b37ed}
\pessHexLine{15fa7a971b95f0a41f7c659505c97b233bd0fcbbdfbf6d34b4e1372d0af07cefca3a68bf656807d794a0891444f1e89a6d739e2a98cc9ce32660de37e3dbe06d88abe3a9e515dcd0b4393f6f3a8ba10b0aa7232b069b8e90782be3a7ef5e2519aa9da28dd3f099bede6179c93e4b1702633633191b187b1ed3827883533978f81cd7375c2ea21f3b53d3599d2afb6bae13da0dbed3946196086ccb4a932ce110}
\pessHexLine{ec2bc47cefdba86e3bbe2af4d5554bf1f7b0e14d4917d847272cc7cab04d8d687de5b7d5c222dc2605e07f0d1bedf987dc92980e4c8bab998656e40bb70e7598850e0adaee4da30c8d6373c820112ec312460e7ca05b92f7354c859988c388968057cabc1441749471d9beed180fc8bf4125c0318d8b5812064eddfb1667dfefdf799af76a5b5e7ace70b3266ef06732fef4f068e84d0d0473adea4a356f9d12}
\pessHexLine{89bc54b2b289f4c3f78e49f102575f429b07d641da5a9b6fa57c737751bf463cb752acfad3ded1e8c7ae43c191729ef66f0a8d997efaabc29ec51f6ff3e602eda32fc7eeb99b33d36057bad5b7225b4c89a13b250e42b433179a91789b61b7dc30ea82ff61599f3643ee035fff0cc5b4297f19bd0bf595a95eab2b8613f4de7063b722d17db7194d7f39d81699e0f1d6dd6cea2ee57f9b6eb633d3f9f67fd196}
\pessHexLine{fde819fe71fd5b6d70b779c36120825875dedc980a5ad7fbf0e115bf5517df3836e275e836c234d9f1e1bb7f76aac26eb7487cf8ee5fee6e17b2b7ed1b47f8ef32eeffe725ff05504b0304140000000800000021001f56e2f081060000a316000028000000757073747265616d2f504553532f4469726563744879627269645265736f75726365732e6c65616ecd58dd6edb3614bed7539cddd9ada33a4e9a15}
\pessHexLine{29026c4a5aac40911571815e04a9404bb445441255928aed5def660fb037d83bec7e8fd227d9212989927f6265eb8005481c93e7f73b87e71c32e3719952cf2bca59ca226059c185820f6fa653ff8a091aa99fd633c1e22925224a76517d24b3947ee222fe9010496fa8e4a588a8f4bc1f6ee9aae092de41c525511ae3b9e7bd38fa0ede3345054941540c10f132c72509732e40257a212b52aa28c43497f8d7}
\pessHexLine{580385a0318b082e175a9f0f472f3c2f2719950541295b86b70ce205cde19208b1bee482c225ca27910af86a5aa44ce1773480e58b80a91fe39829f640db6b5da25aac156a1522d10dc9efddb700896309db3882034df0852099e749aa425e687c2023ab1b1a5dd14225703a1e8f37f67e42116a4689927032363f9ef74004d3226150588170becb1fbf52378401438a2b9641d1ac24708f6b5f7ffd7dd81297}
\pessHexLine{24b896c0054ce033dc6b2a4d740f5f7ffb0306315b30554b0036f4539a2f54d2e2bfbde639cd0ab586c10d5b240a0682c46ce5b4324886772d7dca7c9cc314f38bc657cc640c116bb49c1604630f83f77c79a515cb9dc2869e17d3397c29a9584fd92fd4ba04e717551834e89f58ac127fa9ff36d61bc57e4c14f1a5667b5eef045a534df5dc8306e22abab5f6ca7964dc10e5a77c31c1e509c609f31a532f73}
\pessHexLine{e6857842d0c46303a833bac114b1af20b980d91aca7cced3d811be069ed1057182231ed3502a5ac8d0e038d00b1d71f78031c5281ab1435feffb86c1983039836787ed4014c4126e35efa8856b955dbe33e20e2925560be079ba865b473aa519c1ec8ca4c16904f3324d3f529169b3358c23107894de299ac911d60aa92a78433e7f9b6ba909c1e399086d8fd099d566eefa8bc49bb0e1d22edc045da026ac41}
\pessHexLine{3db1e3a5b2a0bdea099a35da7cef17186711fdd2f04bcddf0df45e390d53a199ba69b765e70158cc49e809cbb3271e378411b5c361283f6325eac2b93495ec89cafec5590388481a196b435b070f193d3c981e461ac035517e56a618d1103f2cd2ddacdc0f3b0251d97481bfd60581e5df05131beb928838cc89ee05e14cd72f1bcfac60baf8f649c9a16fd9df3cd05cc9266e672f5f9e9c1d0cdd49133a6cec}
\pessHexLine{10745272673a6ab2e5938b77c518d5e7a4c7f1a831301ce6dfb0e367649c6fc883a66607fdce954bd5a563c308c5a63ade2e47108c9c983b976b96316539b206156b750674b6a09d92a673d4bb8481964723864182c0558b2f3ac64b6c40c743c3a9659c62a882ce59ead4092d1925ea3cb41f73ecdc32411d468e2d7a4604aa34960e616284e4682936739534fa67b66a44555958ba8ad918b05d650e07ccb6}
\pessHexLine{acf32a309b1d2cf82725728ed320ce9e1859eddbc059ac5d7e0ea7277ad50139d43ddd79747abc016a078bcd92f14415ba82743c450d75ce762a51cb0acd33b0680ceba0b68a4bedae45b2291d6793efcf6a1127ed32e2b484dddc0dee5eef691b111e57d97b088948a14a9cf06e2a3e5b14376bf7b36a46dc9eaf4e2c5a7542b7c68ec7e6945deb29e7f76531556481db0d71d7bc901438f9c72363e4942d72}
\pessHexLine{1a63e65e72dcc3a82b33dcfbb392a5710dc4a8be715855d535a6b99f6c101bb901cbf7105b13fb8a36837a57f4b6d7525f702ef74012e3d9647954ed375727ec20389c1b5f0d9846f4aedd45899dc73237fa30abd2fd008fe0e7626bcdc8d7972cbdf040adf05a809e18cdc54acf87b6f5e53cd7a7a4b40d485f0c3a55bdb91becb9c4767a9d1efdfb2432564a9a227c7857d94f696f29e6ff1b4ae21ea638da}
\pessHexLine{ffc0100c17fa590d78070c71b4dfd890ba7ab4416fa6944edcf64a31f5e9e5e474f2ead51386113cca5826fae400b6c3749df38c9114f9fefa13e80ae1e8d1ff1bd2278c74966dff18dac8dc39d8ed17db00ed52aa81b995918f837c3c3eed79e9791cdd960d1d6c5b68f568e18d4b2e391b975ab9fdb84b27d8fabe5ddab42cf95f264d6f685f1c1dc1358798653497fa0d4abfcfe9ad23d390e97cce2246f3}
\pessHexLine{680d44ca3233ef54e7e6050fd5942445cefa1507c7a0c2231815bd8b2c68426caefe4733be828217654acc33d7423fbe117483616ea35539967070309a57bfedb794b9e059d8923248aeeb94deb8fdbd65b95a177ae610310cde69f101772f49382f994ef3582698a16face791830f423b5f92e09eae375626e3e1c6ddd64ce3c9b5afb0b7c9e6e5a9e5632b76c3ee03c1e64ba55f3db0860684a470770b4b2d}
\pessHexLine{9adc7db3a251a9859bc94acf8b7c5e5d05a8c0e92fb4dc9b39b6e78eb6b95a10b495a221eeb501e7a8c71e6eff06504b03041400000008000000210033b4631525070000171c000025000000757073747265616d2f504553532f4469726563744879627269645365617263682e6c65616ed559cd6fe34414bfe7af78dc6c29ebed164e8522fab1d5aee82ea55d58a42a58137b624f6b7bcc789c8f9e11127710}
\pessHexLine{c7bd7000893bf7e53fe95fc27b33b6e3a44993b4dd221a3589c7336fdefbbddffb1827956199f04e272ffb890840a4b9541a4e9e9f9d798742f140bf952a7c2b421d2f9af286f5134e33ce385341dce97c71cec7b92c780faad9058a1032eb749e3ef908dec41c429e15f86e64435fb12c88a12c78010c12a1b96209040967198c502ce48a8722609a03d3c0875c4d50226d0585e6b9074f9e763a194b7991b3}
\pessHexLine{80b7d57e31e92bd1a825739ec101536a722015870399e27cbd2fc767396e8ad765a64516ed0bbd1786428b216f8fd949562e5e9eb2ecd24afcba64992ed3bd14270c484db4b41e3c20230e840a4a5cdbe054dd04abd8f3310f4a0b4fc1b52f73232065e3531e1cf25cc7f0c9d6d6d6dcbd17b854f739d3057cbc65fe3a9d215382b600275732522c859d45467927f6ae0b8ec019872285bc1989e112c7ae7ffc}
\pessHexLine{d56d898b631c8b6117b6e17bb8a45934e912ae7ffe1d9c5044685bbda370bd8467918e5bebcf5fcb8ca7b99e80732aa25883a35828c6d35d05c46eafb59f361f3b708614e3e1a130e4616a829af39c2119c03996a343dab85828cced74423e804086dc60601c4dc8ef29a1e3946b11780774d399a3b737a2f7c61aa3881732cdbc425c711701d8d9ed004c5755587ac11da4a12068af39e329f2420485993385}
\pessHexLine{14c829e80344dd88a8ac0b65ca4476d2c48653a2ad2fb3bc244a37abfff90d96838e0bf6a54cac51ce2105e55e12490392d5cb0b58ae4bdc03c92831f24e9850e00cc498873620166889b243ab2994ae278a3399f2da21692e121ebe62ea129c2b72b109817d5608f4e466cacf69ef38c607cb51333ef2f8902516f8162d1a103d412a141bf3e2ca7be6a160fcdca64fb7f2ed2a8d142fca44bb5ec4f571d13f}
\pessHexLine{040c621d734c4e29604ebcf40786e0f7c7c96853ebf89909e38d0c9c67bd5d92b330e4a15f6b3a63e8bc806a730b0b5d88e2587b1ad7163e85bccde7988b908318ec7e1ff35688a67e875b6f486a177d6082a48652b3e8a191dcbe0792d09fa094986179894774bd50809f3015f165621a01395ae46c57291b95d93649f98e0e0678cdb497cb11bac4a70f65a1e84fb060072244a2d3770ce78811c3f918e3c7}
\pessHexLine{a031ebcd389f82df0e799fff600910a73293e40bad30b9bfa20be746b2372a7ec9272bd30d7a7ba069a28daada4b33c966691082351c2a5e9c7291857ceca5b8e82da641aca598f1a8d8b745200ef3d9777994372e1f94191f235ef8558de0bcad5fd7d4aaee92c2e20752994ec9a7d77cd9b0ee45ec23ec9f96db3997a22aab1f27161b8e6099b7c62f469bee16e4675f0c0a1811fe31c1f5fe6f48b8869214}
\pessHexLine{58ec10af98a4295cbffba332b38b0bafdffd69acb49142d571e15a2a5204cc6e0391711814d8e3c279d96bc9d024a38efe5dd872e1faa75fc838ba68fc6cc997155a958196aa1a411b44a69584985723002ccf93091c89cc436234a3b4310399e1ad73ba879bf9575cc91eb6c8d8ca4d05a048754326a11bf3def47a90b42c286613ceb4e5687a6c9f30ba85473676cb191eb5358e4bc45e77e7db9346f9c2fa}
\pessHexLine{93d4bcc9f6468b36ead47dbeffab55bfeed23335d9d710caaa5c6b1c77abfce60f58526018525be199ef3ecbc29e6d5e0628983f580d39b2d236ee3f9fc13719e641dbf37cc016a60bce16febb6eab901a047c915dd0716e48adf55199997cedbd6c061d8bd38d66609a072d65c730b1b4b54e56741ba326527b2a4221650684f43d61dafdbce938602158d4bc9cf248e04152b99e965800ddb65afabf510b5b}
\pessHexLine{96c55ab5686b70eec22d1ce8aeb6b90baf1816e1b14709cbaf334dd7a88767c66f7960b7f7e500dfbba641486588951c47fcc470bc6e546fb81cc66eb7692bd65f35717b74d08fd503d9db02f3a6b97834b53a2ec4614d0c9a0e7313086e595423a09b260b13644845029caa5a203c6eeb425787c28227c8483c21ef5059597d0291a5a67c65e66ec8e6ead8b5de19c78280f519930ad656135c776b7d3fb5fd}
\pessHexLine{27167734399319b551a5858d00c8635660640e4d77698ec5f749d675b67e005116afe619d009e9e92532428e262756e9750eb03671346ebea5ed5c9e8887d3946ee0aafbcbc768ceed1e0fec1eebf4e53dcbb0e9f2cdcca344e4f5c61fa0e147809b5a476d8ed9b37b9beb671bfcca73ad42bbc087a614f95849a8c1336d7510d311a06de17a27205277d71c2be64f2598ac563582bd792a71f3349317ff5b2e}
\pessHexLine{d1412337078db5c39196987436e7e242962a4011cb43d12c9f5b559179cd20e7691f2133e623cfdd86e833e3ce5d69df9c2236a3ffb4d70b9b025ef16b91b10d691e82ff2dc3fd19c3d78e06f75ee170b324256cf4288f3d9c8bfa399065b2799ebb8f1dc2311b81f395fdede09e65cbb2c7b38f088cdc15b9d7bd8d599b3c4571664ad52a47b87031cd4ce880c77af434ef03dc7ae559fa62ee19d41bc5023e}
\pessHexLine{85784f6f84d3c50a8f118bfdea8518f12c5cfa8bd9bf504b03041400000008000000210018e85bbb2a0e00002340000024000000757073747265616d2f504553532f446972656374576f726450726f6772616d2e6c65616eed5b5f8fdbc6117fd7a7d83c38201b5abe939d16757c6e9d5c8c0635ae811cb8058cab40892b913045ca2475929214680f4590be152dfc9c3e1468fb09fade8f729fa433b3fff94f}
\pessHexLine{3afbecb6481fce9696bb33b3f3e7b733b3d4328fd6291f0c56eb699acc58b25ce545c53efff4e9d3e16952f059f571528dc3ec45db844ff2e52a8419f93a8bc262f7cbbc887aa6e1e3cf0b1e25b3b002863f7dceb7abbce4e74c2e298159926783c19ddbef315c93f28ab38884b8bd0a93826d80025b15f9a20897f7192c876549c50a10af0c58992c321eb1177c075fd23c7fb15eb1308b18accf2f78b163b3}
\pessHexLine{98cf5e944376fbce6090854b5e8254dcdeaa9090c80f06f98a67e2e117e134e5d63331fa94d8394b4a5e4df2156e822dc3ed98cf4ef9aa8ad987474747b5673fe361514d795895f414270ccaaa58cfaa75c1d9695885cc3b63f7d9d5ef5ff96c13f3820f182b92455c3d4dbee4e2018c94f697f93a4dbfe0c5b28491274959312121d8ef931ca44c32503b8a3bc4498adcb516809e3fabb8996f19f6519154f1}
\pessHexLine{9257c96c88536036da01263e03bde60588f8577606a353e92bf69357f424e57372b4b2f9482dfa3c4583a9fdaad17118255b3d9ae61b474551b2486ca50d223e672fd7e00f3fe73bf69554f26f98770a9f48f1673ef30aa5fbfb24f9fd13a0d4a59d8b305d83cd8646ffb0fc0e0c687bf9ec36acdf4fc1b20890b8e5901082d377d4d2335a7290f8af84f8edc62ad7cb678abb366f1ff353d4e7b51837a89172}
\pessHexLine{5c9bdeb246c89e826392457c7b08b35f88c8f21e27193e127c1f275b1e3d2120184a3cf0e6eb8c25b08026b29387c0171df579720e04b55b9cb2c2f787c45d08b252b8d5234c65c4f938cf53298417f15912719cf0009895a480f7df676ab86227ecc8c7217211cf137b460986cb504b0c92aa1546532035fb00882a9fff816d22a0401c7500681e8c19991c3f65577ff80b92539128e8d77c8e74e30f17bc3a}
\pessHexLine{65f3302d95779480c6e0d840f6ab0dcbb492c64a2b1efa97d47c864a52688ab3bd0c18dd95861b9615878d0f43eda6f065966780381e040f80c3309f9f8515ac1c8328ecc1d75d8ba2e482f699a711a1173b0639e6052f63e478ff0405f15ee0077870c4bce94eaac6efa75bf06588762a2cd2a32ed2a34ed2519e713611ea43f418f305c02a50fd4aeb4fe8cba8870916c736410b190e263072080caa98e7b0}
\pessHexLine{2963c409615259b765d1614d4f4e9703ecea9b3f31612ab6f18563c7e8096370c911fb350cc200122bec810b18908488fc09ab99bb801d086ac6dbc634d71f7258a9563bca6c5021b71ffbeceadbbf1d42ccd56c1bb55b480d543bddd199bc5cb13c4b77ecb9a61b286727c201c095fce0a2b19aa41fdbfb085c410212bdccf2d9045db0e673477ed0f9ecd8b7d6b67aac5edd112a7d4f47923a309e7cc98b3c}
\pessHexLine{60a0260898683de34fbe08c033fe2cbe9cc259738e59c5863d8f2f828ef309227822345d8071c065e271d7d4651ed5a7227dbe85a9eceabbbf1773d028fc73f5dd3f44c845a0c8249b59a065b0bd2b1b519e4fb6108038473466f3345c58e8463a6820dc8735842b7808e6413e6399a45af9241dc8947b02012d8f2ff8f5a153184587a29cc42fb399e37ee0e32fd710188781def1e1782ac0fda8774ec953b0}
\pessHexLine{4307bb7bbe8b681273bae6de6d510219f05e3b382b4f19f3729d56ede8faa185aef7dad1d5763801b075b78b37f0f1083011f1b0d307c5e60ef1c35e5c5658ea398160b876337001d2d50ea5064fcae929ece344e61bde7b9e83eb27d7757a19290ade45047ce02034c968e538cc4c2789b554ad506dabe075d1dad5c31b0174e7b391df4ff7ee3b01f7ee19777bd7dfbbcee110408597a73ccc50ed93b49cb2}
\pessHexLine{7883803e0b4b30eabbf127f6e0a38762c7e82acf5180f6689ee5057610de249eb7ec91ceae622c68b7766e8434cf40c4633d28d32aa8e070d9b7bf35754dc06a29fca3da22dab0d860bd76025e2b5d1f115c80116e0a71a4c8c5be3c6f8b3b0ead59866763ee2345756ee60bc19aa99a5511c2bf10b7d90c8c177d462597518a3a3e62d444078a00754b8d54aaad9caae81da26b4d0e5332aee03fabd6dc5281}
\pessHexLine{57f70db79ad3e0887959cb81156f02c8ade02f84bf39fcad02b637f626146e66eff1990964cb173700ad30fe35cbf0ec05f931ea68a0cc979cb624b76c21b7705fdcf8046705d29f694b72e4ea9b3f3aae30810ce95c52c26d76c99fc154fe12e2d06be88c41848ad84b7c456aba9b882dc59ca2f7a4250c3f7aa8a004e4c2d01a865904e8b15c9ecb260bc9228b0d114423826d7a5a858bb687c776f7f0294c}
\pessHexLine{0221bc0dd31d44a755a1da89f9bad25d320c03a7241fe163d954949cc40079ac33221cd78c0ceedcbe0d5f0ac8e8e2309db31cc48e5523d7745202182df2f522a6a790a3636699e60b91f441ca275a36d4aec5ad8bafb439bb09b369dde37da50554c2a948ba535eb112b565ca3dbbf781944e106b6d0bc8655b7cd4d5bd9bae1338879dfe9f22e53985a8380c47842e4875770855bb27a8c982aa87e06ad593}
\pessHexLine{4fd97688b61bc2f9e694878ac732c9d6b469e5d365922d526bb7f52c7b3dad0a2c986c1e3bcd630b0727c1108cc94f8ad31c2d4e5a05c25e390c572b0e7e21e4f3d557418a7dfd500d90809204f6cc9885d1a8884fb77cb6a680160e401c36b26d27a44c414a200cbea764994931b44c8a5b4aec6116d48329ae08686ec0acdda67ab7b60e48cefae0ae75aa31896d7e805991fcbc1d56aef58117101716a27a}
\pessHexLine{d7c003e01106c6de10723b9ae03e2b8d1c9b24aa6218c45c6453bb98b0434a261de6a242f43fad71d9452aaca18ab289ca19c1f4ad96fed42e3c30ff818d2fe1c3b7762c06343a5c5197592ec5c68f182ee8eac01ec64ff4689ad822387725355ee6d90d314be41d0be574f059f151fdf980465bd8d0b0c3c6dcc3d41244737b357c9c54a58e2838a848e3051c9f88a28d696e93bce572a6deda3792d42f6c6a}
\pessHexLine{2d7f6ba67d696375b05b683d6dcb7eafd521d7261609008fc6c2271b34f7b6c535315d22586796a910ced866ef1502a416d82d15a1ba21e295ca28f539669f8830473f5419389c74021e289df4daae618749b65a935d91015190ab4b8aa18ee6a9739ba3daa87aa14811da1ba5fd2b5f2b6fb76e4c4c698f7a48b2a44a423a54f6eefdfff9c1f7253f88c30ba8622e1c43abdb0edbde859b8a2b678a4b6b0e7e}
\pessHexLine{a1326e9e6aca5b71ad71a7ed24a4ad63cb03dbda5016951cf2e3099bf843506a564ed24a91d4e40a41ee562f396c7d83f6fb29ed775259e2796935212a761713c9a9735f36346c97b61d595eaa08d8917af35b80035515971691f86278acc5dde1c6b7368035281ee0e6ba48de0b46a84b8bdd040a95391c4a46a728dec88877f3da34a12c3478c8f6bc3e0df92ddb4487523e2cb5be2b8c8fbce07c853bdb35}
\pessHexLine{35b187950a7d4d0b0f669380dbb31b61c94eec4c43a07b23d7d0d8ee94ff9a83dbb59d08f808047e043578ebeaf04a5fd9d3e745e1a9c7893b10c53f5d6291f2025022fced82e68e26009e72ba851787829a4e20b4ebc007911a4bb083eff8bf711e5bc35ebb29ea6f3d08a294fdc5f8164fa4554d29d23cc938d64e3f99044cfc6175c1d8bffe69dbc44a4c3aace20c0aff129a11b77512086e9eeac8500ddb}
\pessHexLine{c8eef326f024b0ee4ebb1578835464205e5639676b743130ab68e790271fd0ae68bfd29487d9c8343048c0f6e48ff2174c874f3aa8e994c1bce8a34e79222b404152a2a4bb9b163d9639929befd7b37ac5a3816920ab29940d7f9399447446ab59321f20c6728a79994c8b69bf8b285209238f5507d845852360cf6ee5e59f5ba947467a718be04a8f13a4e04a0aad5fd15ac5594e87d82a34da333a97291c9e}
\pessHexLine{4dd52a5ef57601ed030751ab567ec6f6edaa55bd1aef852da29d6eb93816f32c25a89d2a352dd6611175998f1e4a9d50df80dac29dfe8412d00969a56d7eeb0cab8bead7faeba23584eac1f6e807ec1efcfd186f77b1f7701c08127233245fd02dfad8b45f54413873ee8adeb412f43c4f9e94a7fef52a3da06b56169d370be6b537e2fba6d5d5f70abcae2e7ff7bf805f206637845d5d5e4a14c3696f01c880}
\pessHexLine{c15bc73297c78dc019926c413491d0e92b5ff2f4bee45f2f690b0c0d1322f462cceb6631e2802d9493561b3542423da19660ff54d5a999e856cc1ed2b23f3361504409a9fffbebdefdb032b968bc026debc7eb508aba15ef28b1441b57686938b22a5b7585a6a141a07617978370e77a75aec3b9add26d0a7d28a46a5df602ebc1785a93b55b4b7b8ce14a630d089c8fd5e921e3515e694ae0bb867dda11b5d3}
\pessHexLine{3ad7696c8a0d5a22f519ce342aa67da78b292a37071c346eef5c685c17a1f0c14cb5148c1d7a6b27fb4fa8760c6fead43bc83ad22f007deda24f2ced28f2cc36753547e2f9d231b46ab1deff957293cb6bbb49fde8eb89e13bcd18b698763bc2b123eb63dbaddf4cdeb7e2d697d7706bdc8fb8fc396837ea5599d74d2cdaae339abf8b686f51090103d6eb74fb7a17208c85c5ed29971bcd56f6d570a036e145}
\pessHexLine{388b9eac0e69f756cc329d7c91ecc67e9c7240ea4631f21f4c0d1d2fdd8738121cb49f5a01d80a4697ad7ea101686af2cbfd35b3eb07a5b8cda844f90c362dedab0b32f6c20149ffad94d5481f27d640468fa9b05719678d5fe73c9bab39c0c53b894d8e87bc4ef74e7e8275c33fc2aa218f722ddc7fbf63297da85f62a0e6ce29bd27571ab8f466ddad51dd07a5b80830f602118906f994d6e4c8a568b82b11}
\pessHexLine{447725b05f11b35eee43ef755fee1323f4125d965713d283fc5e156b3e09ad6d8acdb45ecce38f0d0e781f46b65c6aad0bd977113494071d1f811f78d6f51858335b5431798ab97991a3f8e2f1e887b8e20cdc6831c24e934f6da796f7d45b9be0c4ddf4a89bbf3aa20941ef6f5045212426366e4b0eb99ea0a57864e54bbe086b2dafebe9b8d6d47a53e5fe081658b59d9eaf23b14dfb775bd53f6baa55ebbd}
\pessHexLine{e153416fcd69d9644f491574a6ef8173fc3bc4da3ba935d92d73612fa3e3a7f0ff06504b030414000000080000002100a41b2ab9f9070000c51e000026000000757073747265616d2f504553532f446972656374576f726453656d616e746963732e6c65616ed5194d6fe3c6f5ce5ff17a09a4aecc7583f6e2c6417757bb68900de2da417a305462448ec4b1c8217738b4cd458e4180de7248d1632e3db440ef}
\pessHexLine{bda7ffc4bfa4efbd194aa444c9deac93b60276250edfbcef6fe74552673208ca7a9ea918545e16c6c2d9cb8b8b70aa8c8ced1f0b939c996269441e04bfbb94b76551c91978f80a2154a183e0e9d12fe0e5ad882dc485d6ee14e6d2de48a9c1a61212a92bfc9f71c20d2285d26105a113bc949774b914ca008214d7d234211c3d0d022d7259e14bb9cdd585cc85b62aae82a028914a15e35702cfd5f2f3521a61}
\pessHexLine{0b53b9172f8431cd8bc24878e1c83c2f6e2fca4c59f8541a2db30b6bead8d6fcbe468c7af95cd96749a2acbaee9db94b8e037c3c177a150495b45151b2bcb9b83d97f154963685df1c1f1f6fbdfbbd14c6cea5b015fcfa983f41702d8c12f34cc2a855c7c91017a137c118460a21a62a6fd5872729acf0eceeebbf8c3be8d214cf5238850fe14fb02228025ac1dd9fff06a3442d519096a21a8799d44b9b76ef}
\pessHexLine{5bfe3a810bf407994c155b54a051ce8c2c8541458f5e1737534254c1c88844dd6e5852908ec74190c80524c20ae678cb99c229bd602a21c184957a2be12695460600462d537b412727a7f04a69db94328c057acde89c5e0d52c47bd5e0954f745993d1d712fffbaf7010cda2ceb22fa4c92bc2b579f0602d7f6b88ced35aa7a8fb1501a28f7c62a5875b3f0cd045e0956c18ee4b545561c262f14ac368516bb8}
\pessHexLine{82d38ff197ba9589f3c11e19405ba72b32e2c27e2a9b8e522faf6624ce1c1d2a41dbedc7ddbb125e8b0c9d022f1246f2f2035c698191233282da916a076b9799b38c621af196fc63c44a3c6704435601d5b9ebc05acdefbdc477b2e2a67524d231bb7e7bd0bb82d001662acc1339bca931ffa02e234e48a31a3df8dd9c084e90160cb87d8b1983900260c0904e6d18b1449bf5da05aac76c9e53460ff73b0502}
\pessHexLine{d712eaf05770743f30ab9398abc30f493ff386632a2fa1d0590397fbc59970a04fa0e5395a54b6f354e964b209a488999ab0089bd871a7438ccd289016d9c63c1428917c8356f18e784211bf934d2868eed17248a8284cbc4677d21d83b1bdde29fcd6da43fee4ad85ab5691974e4f7be9cc36522a9dc8dbc7f74046fb58eef78a94f2ba2856751966fc05a3c7d2e1d81341323f9d9b8fc75e21adc1cccd909f}
\pessHexLine{33cca49f1726ad1f766cc6a8b92a3ebee136b8dfd77a24b8cbf20f8bf20de59d38c7c8a6f094dcfbf9feeadc6565bd0a39db4666a838303f9866d496f2be244bfe44ca239e18ff23b9bf9797e83c33caa6b9c47e34aceadc133958f03beebda3b7431a732c3cdc6e6ba1876db7d67e826d7722136f2da400871b3c3c4498837d148ad60c9890bad18693f73d81ea584266266030434355e4129ad6c8232a283d}
\pessHexLine{1335ad7f1fea4a328679f25f33a1e91b90f24d2b48e4f9a6888a53a197e4a85e0703989c5ec6612e30eb7e46bae456c845ddcb37b5badebeb65122080b29d12fe65660edbcfbfeef6f2790d23f79f7fd3f88bdcf797221ec98e322ba16a9c522447fe38bb1a86485d0f8b3d68b224bbc0731e6b7e49a6458bc52b913b841f5423ac7373ffc0b5281b3552adf760811054cb457eef686807f72fa3864d9118e91}
\pessHexLine{73a5252bc799d970db8952478c44fa1195c1f6e725bcb7890b57d6223f95628070ad711e98e6852e684ab206cbdd67f4f078e5cf47d08f4882a33d1d91c798d2eb9fa574ff1c85db7bf4d563269cdee432617203e9e741a23578f11db4d0a605171fd860d0c980ada2b830bc4b89c03961841ae0d8bc5adf963ae6dbf7514738943af2c2f764e712ddb880a74c752f2ed1ee4d9a0933d04d653f6a808527289a}
\pessHexLine{8bdff7c383383811a14ebd30f47302553d8f90eb28163a96987a83a74747f0452a7db2702bab236e484a0c7f150b8ba554e938ab13a59760e495df7721765a7595c25885b9c76d5968bd95a8cae205ab6555f156abcd2d6b84dcf0fc6fe714eb974c7b5bacb530efd95dd9cd78319ad2daf059b62cb8363b9a612c4a5ad725e72e259f71af788f1e40257e32432aaabaa050fee08375fd46df571cf8e826c758}
\pessHexLine{260f4f033d3f6887b4c976f33fd96e6867fd7ecd75637b55a1aad7d46e33639135d4bf3d2f8a2ca49f91a081ba376cb32898f3c3a5b42f3399470ba527edd2a63da3e5cd8c173b16a6bcdc3aa8350fb9a0b5cb9e3c74c837a743456134ede5fce960525fa7301eb82873ffa116dad6b96fb39ec53185927b3bddd8b68b7cbc6e96f179b32f21595cc734bcfd4216b03948dceb8c5e4fbb7d2833c9bba345d6ef}
\pessHexLine{d23afe839ed5a5148dc900535888ac926d33e27ba6873a789bb258e4d9a6fd5aa0729c7da8bdc2f3af40179a771fe46a7ce0ea231e7925747cb0d3e311d4a4edc588dffe0929854f66bb58b6dcae85f02c92fda6074bab679d3e6bf6d7a1d9bac21cd1fcf0cfa155259688147ed9196a3fdadeecade379f379487f3dc02b77db3d44f00ebd37cbd676de9bcf6effdc7fdfefa49b4e27bdf9604f1d17da124df7}
\pessHexLine{3799ad97ae9af52e1db02013da81bd4ce7b3b59dfc1cb1c752ffd766da1a911edd5003b6386840a7563f350ecf23fbabadef0f6bcc00982d9a3ecb0e736308716f01b017dd5067d8c7d62e66b786734ac90f18cf771de7c9961d1f69647f9fedcbdd37df71fd3a8566c0672951df7df32de975d677e64257fcc7c6c26c9b5ea1e50b48cd167bce537694496592bb4ed4f788629776cca9196f63350eadab553d}
\pessHexLine{167b27f72602362a8ad3b9336fa276404773b7caf8e8b71ff703c2a70d1a06de4c08c564b8e4712b4e2eeebb1c6c7070c4c973ba883db9c402b7f7efbfff01504b0304140000000800000021002cb7430e920c0000f73a000022000000757073747265616d2f504553532f446972656374576f726457696474682e6c65616ecd5b5b6fdcb8157e9f5fc13e2c2225632533b9a0c8056d1227e86217ae611b1ba0}
\pessHexLine{862370461c4bb646d2529cd863e4b128d2b7f6a1e8e3be2cd0f617f4bdfd27fe253d87a4284aa3dbd8d9341bd81e69c8c373f9ce8de42ed36015b3d1285bcde2684ea265967241f6df1c1e7abb116773f12ee5c1215bd24444f3bc7dd8ab48bc4a5749908f46bf3d6697599ab313a247e7f07d9426a3d1fd9d5f9197244be375922e231a930b204e2ea2408464917242e3986434085840024975276794cf4312}
\pessHexLine{25d94ae41ed9b93f1a2574c9f28cce599dcb774867344a3396907c0e7f02f22a3afd7dc6381529cfd517af29e7ebd72967e475ba042ac0f5e5611647827cc778c2e243c15773b182efd5f36ebaa451420e059d45306abdcfd34514e3ec1568243905b95f064124a20f957792a45e51bf3d6079bae2c0b651d8014dcec986fa7226fc3443859125bd3c60f35d96817e1e3f78f0a0f6ddef403962c6a8c8c9a307}
\pessHexLine{f2bfd128600b5021071d09c68993f1f4141ec853b2af3eb9c4d983a7eb3ffecd557fc8d3172362062a26887e72bd9825a7b0f8bde20df069be85b7e76c5d7bb3e7e5d115830f53cd8cb2ee3046c8afc95d8bfb62ce9ea294cf29287e20a52979df4c49840cacbf2cbff401abbd54a70fc8f59f7f6ea2888bcdd664952cd23828073c23e9929dd2723da9073fa6fcb45f860979aef5565b062c1552401a3c54f9}
\pessHexLine{2f0524052b92003c6a3ea224173401f8294612f607c6d35e4ef6f4b01a37ae42cdf54fff04d10b8e6c09cd48ad87eb9ffe55aa421a72a02aa652efcaf49bca988734012268ec891cd86676426896c56bb2478597a5173eac8f7f78741a0ae28010019b4701730729b866592004831610425a84b924ac10c809f12393bc3ec1c74b78bc6c94f13d61a000588ec080e752b2364c28d9c24b4f709ae47e2ce01dbf}
\pessHexLine{20c792e4985cffe92fc8a4bf5cc5279b9a10dd9a08b36e6514ea427ab0006a56fd59a03e364de19290b582b450e98ce6ac5ba3469fad0aec571e7c5ddaaefce212b06429427ece21e351b2ca218e839e5d0bcbd169c2822e5e0b4eafe4a79f5dc99413e2e3c7ab8f927367d3f64ff43cf48143b906a638ef2d46db4d6fbcaa868741360b4320ddb4b052577d11b24326ae59a60b5f5b206c030705120c8f77b4}
\pessHexLine{9a9e1367aa15d8c55c78657c402ec52e21c5fbcb34f0e73417400f57952f317839748623bd65862bb9dec44371ea6fa795e025a1395369b22778294b7767d626cfbffef40f39b539e74e3ae734d4255e55595db3df46895867cc9b53a8cb9c6fb1ea82fac830dd36177eb7f155c525c4fbc650d818279e4a1cb216b292dfbe70ae620d678b286168f0dff86352fd41db12f29f7f6b502041c0abb84825c19cc5}
\pessHexLine{0bb094c294e4d897e45bb2bdebdab41c2496afe673642f5d484836d0274e22bd75d3d8aeebaa95a5ac64f8fa4ad917a0c17e38286faf1772a59f17eee2e4617a31105e5328e3fa47821c8a6b3b6d69490b456131a9b4e49b614ca9b1d3ee9692b46846452aee28a1c28b9b5b578b010c64ab98624dee9710753f3b644a4decb9db5037812b5451ab396845f0b41b2d4b4f7742724e8a50a65316268c90a8dafa}
\pessHexLine{1c879cc38b7395c182e8d44aa25111df5c39a52b30601e09c3939b5468e179a107b9baaf436ac944596718c56cd61a8b551cfb598c0d654f063fab2b4945783d97d320b242e5596bb0ac0c6c19d790ce1d3bf39461d29bca7f13ad4a958b0d22d98f3ec6f2134201ec5925f7e9fed774ce9e9443e9bd988fe892ec6209a19adc52c0028561365600d9a0a8a6de846225e54a0cd8340643b8968b67e9e5be4545}
\pessHexLine{d23d90d6a85b2f22a1db52954f9b8c6389becf5910cda96045c39f7b7501640cdb5cb15533dab65d7655bc24c380a2060b1c6cf762768998c4514279841b2a3533b47b4aa705fabca7c71667add6286a976e0a1d04aae60c6ae6d448d616d486a92fd00a6958f9264e075c18677036e06f021c88b5e76ee77cdb50ae38e13c05cadba6903dc2fbeccfc9fde118f8e6abb53239337696191b5b0ec8de2a3beb5c}
\pessHexLine{6cd51ab62f55948ed699dabb5411ff1c91afbbb027fffd3b39508976781c7c5849e1f6023e0c0bc6442665584545aa6abcacee16f485ac5ea4da010bca89ecc4d620ee27fba0f6f3f62ebd1bbbbafcc1472eebe5bbb7d26789fcee5d9d4a2b5f854145fa61015d55574dfb1d9c3caa15580dc11ff7737c1903be7001a9a6c630f0fbf4621707e5cd286d083024f63ed0b8a7c49aad716f8041d58104cec02851}
\pessHexLine{a5248f3d9893312ed600c4331865fbb1553c9694a50b4b12256d2669bf90b4e557f96a960b1935ca76c45a6a2a37234c9daf03af6d77d42e68343c770b92e88715125358d281de013b09d94f4017ece84fa9f04f054a03f18a79f97a091d0273dd930a43e8a6578ca758b0f83530a0477dad58784a122a569cc6f288a53e44a1a22faa299fca07d3ead9e8b9db99954ca362ad255fc39cb936892f97b9fef457}
\pessHexLine{e2d7a03eeea15deec941dcca19b6984b4404fc31df4340e3a9c4b779d511afdb703f417c9948d10857020ee99a35ca505308f9027ed4990a6eba926390b33379142d62830adcd6c432e92a712f98a2f8651be5d60249553cc9f93bd6965206973d9d194223b0b61e7c91e361a61f2df2fa4e59191aac6da746bc7407b0163c45ca4e559054d76907626d62cdc4db072ffe39f642f416ad293b5f226f4b26a239}
\pessHexLine{bae40f345ec9aa3339ff56b0654b6ce32db67edc10b93ec752c5e6e3f6e1ed911582a42fa70984a0e36ea6c6c4303526df4739e0886690b1de26fa1163173e9edc2e3e3eba7d7c0c2ca1deae1279c9c19b83747ec016e316e5a364983356ec6448a0b5dbae6aa3c009e6ee4ac46a8eb75f28da3e1a1c6defefec90371f185fabfb1fa831f82687ba962678f3e3439463911be524a70b060a26e0bc7258cc042b}
\pessHexLine{6e88e8ab21f22a88bc19623c1ccf84f36dbcfb33152682ce62acf30e532e58b01b494050bef6f63903098167a7bb6e417b12f14b751d0e867f20ff1c4da54251797946abc83bd0caab362552322fa082caeb1d05a09c862b4272540d890a8792080615615c0feca92af1da02faab2393ae1a8e2f8fcced80a3aeaca606cfe4924de82cc19e5e10879259793e45f133954bccb0a63c024450bde27b322b9ca371}
\pessHexLine{b75ab5fc407a6616c05485739a529619a428c0a8d61d82ea500985a73564f4f4f247b5f210fb868d66bd6801ba3befcae95ae30590f2b0adde89d7c359c8cd58b9fee6615dd34fed00afa9c1f541dacaa1a0d15cffcc87d563a5ce465c1fe5b477daa2ca48536da37831f71f6c56c299de0fd1cda5ca488271e8dcf0f7a84c256181b323789fd731df3845c6fa3084b653efc1cfac0de3cab6190c9a760f9b45}
\pessHexLine{429fdee2221e3e1a3f352977f0718fa15bac5d2c5664e0e3239de0c7e5394f915c8beb04d6266cb372b3718bd683b62f402c03be3e5b48b91a8da122649b4994025514a8b9aead93c9b3f2c918e4592ddd1b132aa22a3a74109d6e43f6eb36f9a0a8000818342e18eb8586c2221278fc8abf55c9aa2eadc9b7d79f3e91ce225c1ef098a956c1b95125335d165767a43381f75741076750592f62604d2ad50cd8}
\pessHexLine{4a478ece4fd860155ad872deb4a69cb3ba606d35c518939c77cac49b1844859c33263fc0c0949b776557a08056decdb2804a517cdca3f88ead7d3acbdb4b15b9eaf1d9893579d954a2d79ec15326ca5d266ee1367670c40ab1b799725aeefeb8836e56144efdb0e27d55b7d5172068b1c5d87059aadc7ec4dae8217962dbd4ad64bb76556316928d5d45d90e1efb0c2d5a5c3bcedc31e17493aa3221d0fee646}
\pessHexLine{b4f395ace9f0fa177e74d4bd3b50f36b6cc2407982c94b781f54f36cf2ab7d4e2bcbe2ad84737b172a934755526bbd2d0476fbf02c2ffa34e14fc1ca4e123395108a62b719ecd3363c0f80b25bc77263f2c1ad8e8f9bbdcc8f2be831c1cd6fd8a77cb4763f085e3fbc8d18c5699ce58f3a0f7cdc1a665b028cec18216e0ab42d21a66eb5faa38ddd0d74b122a840378090833f1829c0b10b38abbbb62a19e045}
\pessHexLine{3900e5588214a3128e3f292ee2667624cb6f1bc9863710453ad31b94379d3bed2df91dd53496637ff19cd92cc2a38dfa4c19352e9269e7867f259bea13b0f27aef0bd2b9395cef3eda37c4b6c368858fa63888cc85815db155e490e73e11e46499aeb7599adc2f2aa761d71ea2fe6b0f916b799c1269f2b0e17a77e79957f5923b3acaa4dafeda0a5bc5dbec0d3e74f5dbfaee80dbbc895ba770af8d6b64c00e}
\pessHexLine{24b1755b5fb986bc66bb9acfc786d979ba5c9a106292b66f6eaeb62ba8ec2cda186d9d8d1a6bd874e5c0c4ffd5b39ff47ab63c2a19e0d8d6645e1669cdd3b774d53210684fec3a91ddf4d27b3de720a68cea3e0dd992e9ba43aa5837d4631e777b4cb941d084b78e03229d001f6f98bdd70791f0bd36b29b7e082018e0598f6fe5594aa2f04e9b638d182489c6ff4bf47f504b030414000000080000002100a4}
\pessHexLine{710b46400c0000c828000020000000757073747265616d2f504553532f457863657373466f75726965722e6c65616ebd5acb8e1bc715ddf32b6e90454881a4ad20c8c2b2024bb226c8c28e32a3008205a655ec2e92a5e907a7aa7b34541cc07102c359e50164994d907f0884ecfc01f63fcc97e4dc7af48b6cce587602e84136eb71ebdc739fd5599154a91c8db6d5325531a96c5be8923e12e52655cbf9835c}
\pessHexLine{a43ba3ccfca4a8b4927afec947453234365dcba516f3876afdcbadd4a22cb4999faa7c3d3f51b991e568f4c17379b52d8c5c905fc1c8b854453e1abd33fbc1e887f4f84ac425f9ad4825322f55a9a4a155a1a9dc487af2f8ec8ce4552c8da1ad2e568a257fba5118818ffce812a379a4e4a5a6789cab5252061125fe51b148dbeb2ee546e5094f186522af4cacd5b6fc91a945888bdc94bab242ce897e515252}
\pessHexLine{605a5e94248c9138bc5cad54acb0205d54222fab6c644a51b228722b8001264e4950ac745ca9d21e44e424f452955ae8dd2c63f82b43bf3a793a25fe91b434d83d96a36551e509767dba0164982201975d535201f4d67671331f8dbc0220f70b56cf3c59952fa8321e895cf2c84b86645be47c749162d5172b77c627d8fd0580488b57238c80565499ee28de887c6d571025c370c9138b9ccac22eda410b2a55}
\pessHexLine{7b3b8c1ea429592c323c312452ec40f252ea5d33c19f7e4a2a8fd32a0157b057667ff63f2ac095d0ddf968f6ce68948b4c9aad881d11e68f2d11bcae46a3622b730a54bb145a892538f1db0b7a8faefff8f7dfd1f38fe527521774b160becd80aba42acf0b9d8954bd96492dd62c9c83a0a3dc406719c39940cadee1e704b1f22267a1abd2ee97c815b5a0a5f10afbb35ae882aebff81b44f97cb2f784debb3f}
\pessHexLine{225a55399dd3fd9f51d022ad683c3b9f34e22ae841830cc5ca0a7244e001c9fc024eb2935b4b3676207e3eb9fefd7fbe7a43d79ffdb391f16434822c859659fbdc91d86e41a383a71f9fd70fb12196a70e622b0681aebffc2be97adcd4ed67cae441923cda084d634d77e87c827f563cee3e2d7758c9c027519163e7e7ad25a7b5b44eac2965551ac130a66c1dee83e147f222c27f9e1f67d51270c2f6c14aa8}
\pessHexLine{c63a01c3fcccaa1296f14a951bab852ee687b030d59291581fc27beff81838a3f5041074419975beafeb23cbab92ceedffec3c61aa6b7d02228d33b1751bd79a1a7fcc9380f9f8317fe0fd2758187b755906539d814ec1c3d2461887a9821dbf66136afc63edff060fcf2bdda0f131333f6ad081098cef7ac64d980d76069172d4789761cf1b52924c6113efd688e8571ded3b9d2fbaec606d43327ebadc45b1}
\pessHexLine{606fb96129ed0678fad5bfddf0e79bf345f355f0774fa758e86401c7007e78f9c69e9c7353654ca4b38d02ece75e05ca3cd12ab3061bb5887c316941ef94e8a356b0762de3823f79efc9269dcaaba09e0ef02dfb8e6ef64256ec8e4be850ce72b046b5ca57459a7486b7467bd86b3b63219d61d58ff077e1f9aa83329e3f51736b79de2e9d8b9e33658276bd359ecaacb8645364932b346205c227942967c835}
\pessHexLine{66089a2aa91aca86f06595bdd2f2a29279bcb3e4ede065bc8d3317223f29e24991e5f9dbb82f4b66cd1c66c734a3bb6d06f7fddcecb69c76b2ed3b0a6f3ad8edae33158a0e58008ed9e33fe35e2d03ec3d7b05e43e33a34748424ad38ea7cf20e1d3dd56de414445b42df1919eb5426a5e654bb88682830d420f520871ce7a1364b632562b85401ad47529d24a0e842ab0a2542e1f411cf9e60fd8f699554280}
\pessHexLine{7eacdb7ae018ef8395cb01e655ae2ee76043096918a52b4609ebe07fd2136bbe8dd448d72014fc98cdaa606338361eae3108f2c2018a6077332b74d231bf7de903110f093e1cfd2d6dc69d9363bef69cf0610960a6b284902bb564af902803354aa1ef51a60cbba3802f5c9ab8f428e337642d6c300312bbb4fac9dbcb1d8e6c2506ef9191c1dbb5d22e10a2363c3f98232e9ce52df46b0da8b385cb11ae78de}
\pessHexLine{94cd28a8d65bd2dd214b4a91ba732150fb20bfeab443b9c5684fd621419d6cfd84a527ebd8db8ae51d3d0bc20d4915b10977415a78c3f6f4e618c3c948306cc78e9feba2da5a73cb9dfdcde039d8c3c10858fee52ed066ad42ade4c87e731a738cd33739c5068db63b6c29702fbfb3eab429de218c8ec6f803e04d7d6530e760731c4c97b9767e404e457ac5fb4289e0f2156dae3ab03ff6c9579d0e9990a377}
\pessHexLine{abd5a94b1bf3020f14d71db0701caacab6aec41c40fe66dbbc09ffee0a5d2df442d061a2ce9ad8e4a759bbfa761af439444718af88e391787a8888c793b76a695c62ecf5d44be9fa295314b22c0ff6114b1fcc98f651e614aaffd0b9cda14c2d1a8d242ade1077431cc6f4a48acb13d867958a763cfefa4d1d901d1781bfabae6bcb3764784d9f56826d86eb78ff75eb56361df2d5539dd333d8c219047dfd06}
\pessHexLine{64abf01dfbee43b3c701e687024bbe24546115a949cbf6ffdcfcb237cf0e3d64f82a4f5c3f868ccbbd83a5d63f8035d6ca30f85392b0ac1d4727cf814fe9031eae4bec0dd228529bf02b78a1a61452782e9f4492f892100166b368a15e673e5fbf59d0f30f91d724fcfcf1053ff06a20dbc091c92c516bc4c15752ad37251207207acfba06f7dca8d7a06f2676b4944d63887251565aa44e2d1c9f97c5d519eb}
\pessHexLine{2269b047ca0365887d658cd924afbffc8c94f57b3c494d5a01dc32d0aa869b530a463ac6143599235568fc48931d7563c80a1f0b900a10149c500426ad6591c952735f0fa39096bb1376888553443d72ddea40fbee6d1c5c4fff9c07d8e4b14322e73d528f86530bc64bc7f2c155c61eaa975d9826c351aa0e464e80693baa585675a008e14bb48aca90ccb295469cd13acc38e95236596c25bb8d918e1ba54f}
\pessHexLine{82bbf6735ed60da65b1f6d32999b5d963574f02e83bb99ec8deaf6acab5ebba9f4ecb6d90533a3ce30de921307538e96f627dde4e37bd67c3f27a963fe1ee95be552a7932a3b0d700f6fbb3b5a6e426d9bd0878f08cb1d0734c4b2ef03cf5e1232806a2f99187b9401acabd126372614ff63ad748ed1ab8adba94fb4754ea579003767c7a3422823b532f4fe3d17392291a67e8543aae6d8db8fdff6d98126f6}
\pessHexLine{ffa0c76d4a91279ccb7937dd3873c5edccfc65b5161c97501ab8bb02f08c3b7d42afabacdfd9abc737a73c54a88db1a9e6bb9fc738a7eb9af4d5a73937dad3e94c379ab3c5eb86cff62ebd4f1aabb931f5567e5cabf5140645af33f84babaed019f5ada56d61e8a276b44e6921e62327f38544db03d74d3d1ce911b7b55c8100c1c6df7cc142f40e31c1d17ca90eaf8980b80bb5805740b0ef73a97399fa424c}
\pessHexLine{d052a52a4719ef7ca5ebed2395f1d755bb613b0ff38eb6986db83c6fd5a7fd56d41d4c3e9f744ab37639cbcdac3bbd1674b7ef1e1dacc9f663def7598869dae8db8d3c4785e0b7e29d790f3cd3769f38e29156658f3cbf83b3b53534a7f0f57d98a4f255d301376a9db7eec7cca0966ac339d68b3ddc473c604cd0462b87a92f8e86cccedd25b59c62b834387c5f1234d7bf3569dd914cc9dd2f64532b037f71}
\pessHexLine{09cdbe7fa82f591601627bc3175ab95b77dd37b348d66982a99b311ef410cde1a52e3a20b37cb76c75373721fb7dee1aecba03dbbd59f2a5eb776e79377e3950a8b964f46ea2a14afd53afdf789460b745638f6c4314ea798a1ef1f6501ba0eb6040ae059ff6757918bb5fb7ef6cbd4b7d22504b5f3697fb20abbce23494af6d6dcb25dc9a988b4a683ce43586ad751bd63b82df9e477de4b698f3d26717c770}
\pessHexLine{f370fd83e1ea3bdabd55682f24f2d7831160f52d15794c1b1d4590286953efef0a400f8307623f568c6f418a1626d421d1c0923750ab134a5a01e68608d18b26754470cbf9e3d618b47c66d0958b28f9cb1e4e5ab26476a7077a5d6b168f37dd528f87fedf72c2336f0119ea547639227719120e6450b6e297e0992e251f7cf85adb8e8eec3a876fcae2bacdfd561643ef50dcb69a6f6b36132cd07b1eefa72c}
\pessHexLine{dd1151a22e434e72fdc55fda94c12fd3835ea2956cc3ffb0d7a850b1a9ed5626135aa562edb0de7b7d04159fc8b89aa812d94a22e6fe9d26fce17785dc6b552aa6e0f6442f2f6cbf96b4b4b7f4325df9179446f6051edeb6de09ab267c31c37aafdf5e6abdaf145e569af286fe05203e0c27c42c55ceef445c4af72e53ddaf7a38df2f67e3426b50686689e2da6164aaad0deacc284a4559bad7ac1297ec8637}
\pessHexLine{9cd29d7de3a7eed132aa1123798c6d0fe934f063bc39b565c3f59ffe45a743f4f3b4ba9984e3f14fc0b887f87b0a39e6e64297cd56fe3585ef48d3f1dd9ff2f2769bdfd08f87a365cbe8faab45c58ae55bd4fe070c699cf4812358c77cf0f97deacad3f2b0d83ff66b46619c1b83c53a8bd4f36cedd69fd35bdb1ed44f8fec0a9bd3c5bd30d3fa611c6731e825ff0b504b030414000000080000002100923c8f}
\pessHexLine{e117050000d811000020000000757073747265616d2f504553532f45786365737350726f66696c652e6c65616ebd58cb6e1b3714ddf32b6ed145a5d8921f4bc72ada022ed04551a3f1ce70061487a3213c434e488e6db50910144590eeda025d76d79fc84fe423f425bde43c344f4b491f02f4a2eef3dc7b0f49a52acc134e48962f13c140a499d216bea5364ec4727e4599158c902faef943a60cbf8152ce70}
\pessHexLine{fc4149428e669f904fe11b69f98aebd91d4d721e82e699e6864b4b9d10645a4522e186908b0734084ce5d20ab9022a43302f72aa79380b8561a847255b8308515758c10de406ed2dd760630efc817163c0d0344bb89e93ab189d006a4324a4b01c520c9be38b60340183de798a86cc1c50720da102a92c506338a668638a9f01bd4b9ba78409cd726131568c0183f70e51543181664297c3922e4522ec1a127a}
\pessHexLine{7f084ac312f3c0047216a3a1d2c06706d333764e664784489a729351c6e1f2e2d9b3f9858fffb240831095710986e15b085f89d57719d7d42a8d30dd512de832e1f0e3fb77700657eb8c3f7905d75f0b69f123bc7f774348c823c854962705c6930805517af3e677d8fcfcc714bfe11b9c2d60f3f63710871081f03a25883be55140c00c4ea65e2b5658bfdd4a22727e6001c70e3f0927c0132cd1b1b7a174c8}
\pessHexLine{b1d2975468b357bcf0a41305b62076c51dbf905cafd61f90c3f3532295642acd72eb81f5483c62e5cfa6156fc6af4e2b6b04d3539aa78d1204340c83319c08e0a351ae080e4a4c2344abac895b2c6b3c675487ce0486b15ca33676347bdc4833e783d14a4c6b8bee6170de41c9640dd75bbb8785d143178be1766ef2d4e786136ab558de78dd003af83860d0ef49db01cd3234de30c4945c69d051520a60ba5a}
\pessHexLine{a17a507e67d4f87c049c3ffddcc757bbdb03a53aa7eb42783c87ba80cdae0cf88ba0dd635e697464bcc7565bbb4274bad4c55b875e059acb4825615bb7a357e8a0acbe87ebcd9b5f1f29c7a3283711dea27b2f6c8c0b2fe1078ebf2e6aa85f3a3e6320aba5a7a091a9b770155105090f760ea347a7ce7cf3cb5f7d642a387a09a07d7ceb441fd33b0eb19bc4b7afe1b698f643fce04cdf3e3f6d7441a1754bb6}
\pessHexLine{1d755b653c90739df5ad5b948990c8bf5e98fbfd2a6ed0500d84bd178c075b3876b09b77738a8cd602a4d33b5502aee27bf7e54d85ccd962bc3a110aa994afe836013fe44e74a4bd7dc493b8c13767bdb92b8aba25a42ad18a95dcefbddeaf821da4ce81400b9e1ec1e051c2e5559f2d60d2efbd82d00f30c732da72a533a3a5918ebed741a12c3771802d66ffb741954aa781f4c3d11dd641cc7c03997c894f}
\pessHexLine{9d25f95e6075fbb2dafb2693d6f653af77fa62daae759ce241ead18a17623e5427b73f27472d1fdf634483117ee0665b0e7e90aad0d7b6b0de8ed3fb1ac669bf2da0efc4db2dfb6877d3bb7eaaa9aa5b7854ead7791297419ce1a9e0bc8e685a7defb2f2fe7194b828677a725ce1703e4ef8bde4131ba828285fd156454ae38ce608aa5cc343790f01d428287ac73ef54f68ae46cc0938721f65998f8514f59b}
\pessHexLine{5c3a80a70fc425aba934259735583d82466ad35d78164e7d6b7748717cfbeeb5f1605f329524c2b8c947ea2a2e3a88c018174db6f78953efda31a13fc70e1cc6eb93eda23c01eeac42c9ec6db10e99ff7754dd3895c8a1534943abafd7688c0219e90eddfe5954a3d83c9b47e1f8c65dd367f0254e19f715a209dec6227fc5c5abb6bb2b0f5cc25b375e7715c7ceafab88776abce0f68bdb500aa80dbcbfc0fb}
\pessHexLine{fb77e66e9cc20a7b2755a98f0a78aa8ef8a87e3a1aa6c4e156de6eef131cae50dc05228a363fbdc691db52725411db743a3f6d0cf962176bb5c6b835605c8643ff2efc0d504b03041400000008000000210013de0f62f3050000ab1400001e000000757073747265616d2f504553532f46697865644c6f6f6b75702e6c65616ed5584d8f1b4510bdcfaf28c4015bf14e3639aed6e143241252b220925b644dda}
\pessHexLine{336d4f939969a7a7c7592f704311dc1082732e91805fc09d9fb2bf8457dd3de3f1c706279b487059d9ddd555afdeabaa6e6fa9b3a69051b468a6854a49950b6d2c3d10362fd434fe5c5811df5355fc99a8557a85d123915a6c469f3c96e70b5dcb0905bb5a6243575174f3e883e843ba7b0e439aaa4a9815f68449735215099aa9739951aa736964658f8c1419593165588f72e93f92aa49c0d818b1c2292bcd}
\pessHexLine{4ca4929e001c9dd1d11dfaa2b24f62ba2be0d4c8b431b55a4aaaad5c10fbab235d49ded026839f0c1f6d63aa9aa6da0285adb1503785757bfc15501b5150d594536948cf6861f454d67174afa95c56d8843378b495ac6b86078b25f29869839c6a6b546a0b240aaa64c827a647390c332deba8d29656d2fa536491e7c2487c49e14d5573778e9c2b239712e93009a93269a32c22970b5508c611474737a3a812}
\pessHexLine{a5ac17ccc857771f3e846460f4bed64f9b4514014a836c8ca4af7d8e83333aa1cb1f7e1bd273a63c22109ac9732c7eb960973470ac0eb1e1b3f6e65194c9592bdcb7c1c7f734f0fa9c9097e2f2c52f587f35e47533478227ee2b7c110d0a4d85acdae8837caa1bf07d4258bfe1762e7f7a85c05809501165ccf86694f3313619d331d305db977f54507544c7972fff84912c6ae9c214885aaaac83743266db2e}
\pessHexLine{c64dba3da2e9ca9912e5622983676cd0a90738a63361e34c2d93c226b52c66200d0b28ef44cf924a2617d268604212d315653255991c068fba9473e121792c286a543c7c7aa600cd6d21a940d13898b469d570c16623bad5fae1e47a274e7b2742588e54c973cb8182483e5e3882fc07214b8fdae16c413399381cbb4a1839477110ffc6268a03c30dfa7cb38fa10f7fd4ad1db9b5370782de2f3144b852139c}
\pessHexLine{863b14668a2ee7be499cb07fff45d24d9bb75311c71da62802bfdac8326498848e3fa4faf352571aeb0fdd2078c05f9c69e8848de638bc3106aa0d8526f19eaed09a0f793743cf25aaccd59502c85f5b11b573ace225c6d9e58fbf874fa7bdb8580c0398c6ad7b48ee6886dfc60d4367dab8b9c50463e26848d16d27b098cb4a1a51a80b3682fbe7cae670f11de5eeb0ca697cc7a19aae9254d490bbdff16e07}
\pessHexLine{b2d4cdb4b64e729f408dbb881e7b0a26fdfe739fcdf3766f4499b23291cf12a3e6b9856f6f9d3907ba2afc38a81785b2899ad50e1ee5f219e5856d836f1913c670e587ab36610556b89cb8a8c242183039eb36d83385ba69b1d6750caac1b09fc5316b0601bfd9f5b8642b40989b4fcd9c0f3bed72d5d9a5b9a8e692361a711c2416963d6cb9cc055ae49dce426820670a572f526f935da73da28f9376b4b47a}
\pessHexLine{5dbef819c826dd9aef632811d7abb25cd36c3ccff09b177a04ec0a7f9eca55df9f582c7003771431955b7bae4b995e7eaa2ce51551636b04de0aec7e8d625f417002a8e4de9c7d0bea8693d795d721797bf4adc99aed4dbb039df9d2f0f7a9424d1c58c5eedeee7c389a0b6ead19a888c11a27ccf409c71f3de6b0933043d073c32b92c9ddb5d8c7b84f078fb92e4551e0f5e62b7ae3e259d7760b7e53c1a43b}
\pessHexLine{3d89de6f875c5fe47d7d756da50f54f9d4cfaaee35b5dd597dc97b26ccb213bcb7d657a1870544f6ef41cfba9f61089cb78fa98319d9bed2dddb22f1f7ed7b7ed41e7c5f87f70e9fc3725ce8b97b41fda7efdd777cd7b2ed95edbd86ea89bfdd52b5ae775f3fccd8f5e7b17b3a6fbf537dc67c9ae549f8a711a28c28a45ec89975f0d625de2ff00e212c6e7574dfda33906887fb4df647d4c730f9b791f846c3}
\pessHexLine{7083441e897b5ff5dbcc1cac4e18a6c7213e7bec8d5288e23dec7b5504f2f49c47d5eecf0adf321cb693de2f6dcfaa35d68bbdccb42dd021f7d4e71793cd653ff35c31153271a15c7a71253f1a62f6999e793ba8069d705c89a818801886a7c6ffa6dcdcff040af79f86371e9f3b3ff3f78dc6636cf6d8e8c6b78ff9fe7e91edfed00a59f6d1edfb6975f5cfa5fe73c73b1b110f1ca8173e880c8f1b15abfabe}
\pessHexLine{1d115e05321155165e457e686efe0ef5a17c627bf922b5c3d8752ebcd752d1bbb5cefa775627ec46e8d78a2c61b0f38fac7f00504b030414000000080000002100366e4ca8d1040000cd0d000022000000757073747265616d2f504553532f46697865644c6f6f6b75704c6f6f702e6c65616ea557cd6edb4610bef329a637129164d547c70a5ac00e1aa0508b04e84550058a1c8a0bf12fdca52d39cdad28d0}
\pessHexLine{6b8b9e73c9a1057aef3d8fa227e9ccec8aa264ba859d8bcddd9d9d9f6f66bf19e565dc64e87955b3cc54042aafcadac0f7d76fde8c5eaa0dc6df96e5baa93cefab196eaa52e31c9ca4c6c8a8b2f0bcb3e117f035242c3caccba68861a98ab0de0e35867594425696d50070134626db428d892a54b10293222da2a6d6ea062156a28daeb13c591cc1f0ccf38a30475d8511def388fe92571acda2acf826e4e1e6}
\pessHexLine{354657589914cec7e3f1c9d937e48c596268b49cb280a74ddd44a6a9115ee34a6983b586db146bf480bc800bd8fdfc077f62d17e2712a05d7931268085219fdf4dedde7bf0d7b8d5b4f881e0296bdafb08d300fc5cb95b81fcfb081713d2a6124869cd87973065480ae0fb33da9903661a616ccd9073d5ff5b3161bd42632dd09225dac882eea235af471cdd04c6d6b816a374c4511b48c32c2151277506e7ed}
\pessHexLine{89c42307253c13b9f6885ce3230b8cf849c272fa4e509db05de7e9a5485bd3ac4a4266ddcfe04bb9e2d0efde991cee8ced855e7de2bb1c5bef877667d82a76a97c40b57362afc10abfb7c9a89be2b1b91059d8fdf25b2707472b72ea27180f2803931760576b76c0edb049b1e3d4ae29bb5c12dd3d1d781ef95ed698b3fc02f3ca6c1f5d346b4e52a7ccc97701ecbe07bb0f7f66e5809d16f1dd87bf08c09e4d}
\pessHexLine{8278b9e5722be2465e39ddbd55269520efb02e25c02493b56ea288ce552a38101d853023d303790173683473874af78f2f2a638c5f15316eba81f2dbfdce3e7dffa52a28cc7d06c817bf1ce561057e420129b6a2463761c65807c18822bbe237d7c5d1f1d893806cb9231010fd74494b79337cb2fbd5de4cd7bc4b1b97700e3fc27a8fb9ff20e8244c2013ba812bcd89abea2348fc53d61cb9580ec10bdda879}
\pessHexLine{b0b7e07c4e97c148898ebeecadb0c03accd41d27c3dd38cda8f3270d89ddd33b171f138d2874a9b5e94cd74e58374b6d5870bf262197fe0722191c053cbf57424ed172bb88428dfac81377f6e99f7b763b96ed2b7a84fd43d0963dc15127e5d651d93434a358dd2c3243a545223ec151e6b80a03f98c3152310647aa6cfb68ebc6aa9b3a28e5ee9178868939b22c55e5c4eb5b9855e5ed82619a43482cbf7ede}
\pessHexLine{a3a356ab74af64d8aa22fa3c51d7bdc9aadbc73a006570816f1756537ab747271670cb22db76d3cc6b9849d71848c00322c8df6ba4aac3ab5706e71d1b0f26237e824922087ef6d719e60b9a4de6f74a06df120cdd0ea167dd4ccc0f75e4d067d83efddd6d4927377aa0db971c591bb08a01748aafafc6c8dcc14531f91f065b235cec87d00fc65aa83b480b9df0d8c64f89d4f94e5bd0ad58a9b5cf57ef1fd5}
\pessHexLine{3673b135775479c78625c73c7e0ee1da0d9759b90a6be2a15c456146eb3c2cb6d0142a29eb9c96b8a179d3600c32a66a1e7629e95472dcf23d4db32658ceab51370469a8654ac50db568e6a9de71d5969e8cabdda661a7d8478f09fdb4ef4f69385a395ca80350779d3e89fe9d578efe2f409a634f1b3890bf07dd1ed8756a415c3eed6684798d388d3d15623b7451a683c5521cfdbc19b6d344dde869873bd7}
\pessHexLine{482f7aa7222bd87fb2bfdbb6b9a648ca2c168f69a5ab4c99854ab4b43722144f6adc966dbab4ab13723922ff7672a66769bf1fd7000e0e5c3e7fe108c343c2b1f7f7d0bf504b030414000000080000002100afafcbf77a060000dc1a00002b000000757073747265616d2f504553532f46697865644c6f6f6b7570576f7264457865637574696f6e2e6c65616eed594f8fdb4414bfe7530cb7847addec56e2b0}
\pessHexLine{3415505a81b40a55b72a8755881cfb251ec5f1589e71b3bb2d120784ca1589732f9580af954fc27bf3c7b11d3b9b500e08750f8967fc66deefcdfbf7cbec4a444502bd5e56cc121e32beca44aed8b3279797fe537e0dd18510cb22fb5ee4d1b35c2cf260d5eb7d7105d799903061769184507191f67af74f3e618fc52a4b40019bd3f2935c1469c4429ce409442ce25a34c86f58a277666bae6206d741a8184f}
\pessHexLine{23b8c6dd5641aa78287d7672bfd74b8315c82c08a115d4936b080ba35c64901a9917c12c810a64337bc91729443bd35d564a505391d1d66c155c3f87f06bc810e983e170d878f70d04b99a41a0a47e4b023d1583c861c5a482ecb188601a8a3cc76362afd72c656376ce363ffffe23ebc76b7c3c650fd97a80039a1fb37b7ae28cfd80933d867ffd25dc487cf512371039ae7ccfc6246ea7376f7f621cbf9f72}
\pessHexLine{dcd96b1a8b0622b03523e12b3eb13baa205f807a192405682cef693f858f1dab2bf228299d60e5f0f033f39fc382a3c9b9b46ae2194a4a3f1168147ea18336bf1af03845c3b90e0fb3bb3521c5b7af489174136cf3cb6fec2baed0fef24862dce09c59397c1e59015fccc78142c4a4958c222d5b411cb44942eab63580ca0566d8b244bf708b4afc76951d8f764e13d21083a1799ee7661b172bda55ace58006}
\pessHexLine{3ea002a784c42f5a0cefb77a86a4cdc655d7cb01f966f3f68f7f8ea0ed448f854071f101189eb63be94814d6f32336bb412471f00a584cc33285adc6feec8689152c02f4f7d0646e17540b12b7cbd7ec0a43d663148ff8a9a5f0dbc84d18028e4bad92d4ae315e2e51755939b0546081d0aae21dfc98bb383dc32dc2384817502e370bfa0705a276c0e6dd9f2d99e4b5268dd791179b777fa13ba6daaad27a59}
\pessHexLine{5a69aa7d8c3556e545a88a1c98f6789f6aa3ae8c03b68e21079415853253641a0961e5b1e59ba4f135bed0b5804a851dea94df8e5d4ebb995e0473362b781235cb717ba15d3a50fbabd6b9b1421b3142b5ab4085315bea0e87c337182da34774be786e7e245260f84047ab4fd21d9c965cea26307aa43d420629d4c6131d9d1ab706ba34d98245a04f2a11c3c0ce20c6c694c991caa4484a0bce3e1b5845088e}
\pessHexLine{f4f8784ade41a91864d875230dce27f778e691ac320f649a7e2aeddbed8df4200f73c57e07342a08c61325d2600f7ea37a844740a2f93cd9c2d3077d0cb643c3c4a0347eac435cb683a483ad22fd14055d9d42ce54684a85730b48210f127ecbd305e22de3ee167241a147e6d158166188e23ca64989948f8934b961571a92e7f2cb689c1a0f7b0d6f79b87af2b9a983cd23fb1f511d8ba974ec01c4a79bf498}
\pessHexLine{cd3e129f26f1a1ea16ed94b69673d2d29149872a0788fce4601e9417e96ef75f368850bb8ec399ce1e2515aad3aa657e0c97e9d65327337b8a84dc2d13ba22348b01a1f458170ae2350d7233d92935b6c7188e13d5a8d5311c670fd122141a84c5e0f8554d7386e17a2ccb6c744b36b23bd2df21a16e0881f9eb1faa7c9ae5803fa2ebb935f0551ea4b2d5324d57f1a88f23be5b609dcba6330d6e7731ba63bb}
\pessHexLine{de721147402aaca3717afd238f7fab228efc53fa38735f67e84ffb96c23668ef64fa345d23eb8ae1092b24e5441c1b82c853ae78906c99e9d8b5813a05454e758f3d1818179b53eefb418e59b502c5431c8422958a0d91753d7cb35fa6df48fbf1e08045db8d35a99c5679b531f1c3d8750eb24854933f27b59dedbeafef6649bbacb982b1e4ce6d3da13fc61abd3823d280fbcc11565c125adda447e486a1fe}
\pessHexLine{811641c82318d83ed5257b5a93ed963b6bc855e2f901a940da1c59ce5c8d1a1d3425478e2c418e2a54f8fec909bbe08a0ab28b377e0b91bb1bcb8c2f3c7349960a9c80888781821398cf79c8b1d6dcd0e48a4bd0d7658e896dbdf3dfa46307529e36f6e6a8c7310cee5fbaa149aa915aa98683dd4ebe47d6e693eb0807757a032bfa966e48bb0bb66fe3a63f4762503a867abaf341cd2c5f5fb80e1a771e1487}
\pessHexLine{18c7d50c6d8bea9df6c82953466e8abb96d7b5b6d1dd78edcea5fe43e22e56502b0c988b438fa27148b71094b7d418ee2804c3030bc1e911c5656fd1c01eb8ff4cede6163ebbaa483749d97759959d51147f59360927e9646cec68cc1e39d897a908cd531248f5389020cd30c4e1c58bc94720dd40f4bd16e1d8dee4d1cb68fb9bdade7855b9c9b6301c4950a66665c95388fef4da2afe1177161d97137714ba}
\pessHexLine{da5d442dfb900995e5a472b3d06673fd7aa172dbe2b156d7ea77f4abc25e3a504fddff2fa1bf01504b030414000000080000002100973c37afd00b00005836000029000000757073747265616d2f504553532f46697865644c6f6f6b7570576f726450726f6772616d2e6c65616ec51b4d6fdbc8f5ae5f31bd8908ad48b22d3bd968d1ddee06bb80eb2e92c5f660b804258d4c2614c99054242559a087a2d85e}
\pessHexLine{5bf4eccb024d7e41effd29fe257defcd078714495191dd1ee2909c37ef6bded7bc192da2d932e09d4ebc9c04fe94f98b384a32f6c3b72f5ff69efb6b3ebb88a2d7cb18fec655203fba9380ff314a663f24d14de22eaa605efa37219f99409ddf5ef1751ca5fc9a49f8944f333f0a3b9dc747bf61177ec6133760733f84a7a315cc64133f7493cd51cadd64eab1245a86339b2d533fbc6151c8d9d48db365c267}
\pessHexLine{47aff98625dc9df5d8d1e34e2774173c8ddd29df12a8c04e14f3b05a9e5a09529e39518c3cb385bb7ec1a7dff038f3d871bfdf2f8d7d072c6713ee66298d224067c6e70c38256aacbb624fd9dd5ffe69b1f797e2e967d685d1145e7e02bd44097cfb955d5af02e66c0847187b1bbdb8f9736e2497b0b3766dd12af3d1e4ea319405b77b79f3a9dcce351c2179aae836a62ef576c07d1eec29f49068126635d6f}
\pessHexLine{01aff8f1190d7b2bfd3a647f026aeca980d302ae8847ab4704bb5ffb1910e845f34b3783219869b131abe39da65e01d035c8cc261b409d8271c1a2071b76a548d8423144c166924216010587e8d80cfef416d1cce16fe08b1364cc5bd9cc5bd8c4eadd5fff01b6b39cf26fbecf009790bf77c3b36f03be7040b7d762c9e284ff0eb902a5853bd516442c00b3cadc0410c1f0733f6421aea1322d44d20dd92376}
\pessHexLine{6e89f5eca5198765ecb9899f790b9e815f747bd3284c33d6b72cf6ec4333cca005ccb01166e6bff541bc6e14cc88f76310639ef0d4433e41fdc07ef7353ec0c09075271b36e3539861598d68ddd94ce28cd8491d4a18386e4429aca76c5435d84e2d7652c4d6c01f7fb38468431ccad51ad5e18581d3f682073c4d6b109d59ac5f40946bfd2c473ac3d8e668e3fbc90d963c3dc4fc8467be1578e44730ffbf4b}
\pessHexLine{9f21efa5afe785afc23e0340e4b9c11cf9972890c4633694831429f2b1086c1be1e528866618ad890b3017e0e6cb90bd62e32f21706610e75ff500175b814a61ec03680c46faf438c0c7013d0ef171488fc7f828497e000b404484f7032c1bbc003d7a19e10b851c0c365fe93593aed99b4451c0dd1007814ba52fa9cbf118f15884c8d90f51b70fead5aaee2d210e75734d5a561ea565a871defe2f96bcfb4a}
\pessHexLine{adba0ede2ad411a50262abc77151244269dd62a15ef5fcf422c3709e1beb360235f5958ee890e89da99bd2b7675f7c491c18515ef262abc8490cd8ec0fb17c68d0bf86d10c89880ff8c368eaa0cb951cb36fd9b5638386b1a1b50bf371c3ec9386b1d39d98474588ca80a3e5aa1c1db4c0306cc470dc02c3492386d31618468d18ce34065092f38e279148fc22b95ffc689733fdefdd2cf1d7941bd1d3e494f2}
\pessHexLine{d774399d2ac4e02560e4644ad768ab2c9907223e4ff83c7a98fa6030920542a357ba3154b133e1bd95b56c2137616a225466da3baf4b7be7db692f0f55b9e0649b0f1caa7c435502de50fcce68850cfaa4509da67ca9db16681cd0ffdc5feb99953af87f45ec7dd4201759b83e2843846f5c60cf7dcbf1ab08e55fb068c16f5ca847c6d2fef70becc98a5de57c1503b8230cf61ac088a847c5c12ecb15b2e6d6}
\pessHexLine{8ba50929e433cdd85c572962b76df26b2053c8878097afdd29144fbd2c71c354fbb1b295065556fb191596250ba37d581f7661a88dfbae0905cc41363628a91ef75717e9e41baceaa4e6cb9b40513f17aa2f90a26e6369969dc5f2d4b2f6b1489be5e6e6e07734d1a9e78637606f07074ea2d4d9d7ce30ed042e6ce04442382de90ff6084234c59db02cdae41a25a813a413f896bb5c4c3e17ef17f6c490a193}
\pessHexLine{789fe89b6b6c5c44c85c709058cae1c5366bed24ddbbdb8fa720a8d2f2dded271d1d51569da233d70ff204ad1c47e29c634f49ec6f701f233685e0b53e288a0c118b036a369512d076beee376de871378c040053e3e6315d4e205a40d4d01bc3810c73c4e3c06a39bba696831dd4f6f613a51bee40cc039e33056a3936b9baa78e8149442cc489a4428bf0f94d845a2a72a14f5b3714f26539dd5361234b7743}
\pessHexLine{9afa0cfd830439b3ea1b0fa32a4122b3efd06e4d9aa25e55734378d8f9deb23ca9a30303e7b5749e54b75182e8054f71e3fd5e4700e1cf86eb3241edccc42d26f3b0f5ecd3add9c457ebf94f0af37515a06258a1ce3c3894b5af01740cdd97563117e86550b9bfebcf350362ba99e140fa50023266402285329cd17fe241cad52b72a70b03e047a1336182c86277bffceb7e25d5367398a844af4e56228d92ec}
\pessHexLine{ab2412a7a002183b2a8c1eed521a0fef5f6ba6af3ca0deca4651108c78a8929806acaa030925fd21bd2aa2a8fcc3ceedc7369522a01eaa89f5502dac860656edd859c3d8b989f780b6d7a14daf435b5e8736bcea21ce1be73f91f35bb6cbdc70e6407e9ecbe3304cdf7bf7bb443c68d1f51aeaaed78e5da7d8b58954cff21a5f9535839151abe917c106bcaad8526d1fa37241d90058ac0f77e21db5c57bb61f}
\pessHexLine{ded23ebb01b2bf27e2227827cd92e5144fdd19c6b3d438c75e793cc15401dacf8f3be814282c7e10ab607c22bbc203ff97581ab6389cd68664f4c6104cb044c759f271fb0c2bed551e5fc1e7cf38b9423899d61074fba087a84940910501ae70a42407292b3e1d577743e40401fd9e343cc66c2749536ec33c2980f18dc4a1ec25921dec22e90dbf8b54c3c31a24824d7aed8b4905cc79ed203479a4ea058384}
\pessHexLine{ccc972a17751911caad932cf9a6fece73cf65c44d565b4881c7989296d5974d2f3d940af71baaedbaae73f27769a3098354c1187aee65508ade91ab7efe95586d5f655bd0ee56680357116ab33a97d5d98698fa5e9e58edddded475d5fdb46d56817eaa9bbdb4f169aaaae243f8727807800a600eb215c094bb97fbeb45351159a37d1cb5bc47d32e1c3e4c187c9820f9403db66c0bdfae156719f503c331345}
\pessHexLine{d8f6195273cbb35fd3f2fc3c6c837bc5767cafd84eee15dbe85eb19dd561db3aaff156d7d4e39696e04a535001a5e62c42845a5b85373b8f28825f154dcc2b0efb9c6b579d0fc88b959e48b5f22a5e5ede5181557543b4f782dff8c05f926ed55da0a9d2c53fac3ff45d3de323cab8f555053d23735261e4f03798332bf3e59a6d68e057756f71add8368aaae77e863caef122e3a67e7ca33365ed45c5355671}
\pessHexLine{b5a31b3cef1056829c8d09a38cdcb0d460085fc33af4f81bc79fcff15f6f1127e5982106f91b5b62c2db8c5084e3ff74468557fcb0268f70e67ffecdfc304b223238951e283f00dc4df25572935f94fc3ecc24986999656180281ab3940974edad6db61b68a3edc9db664b1c8c6a8eeaefb0a235aab55736ef4ca324c16e7161a34046309046e0e1f74b2a2ad5fd547d3bb5a29af2e4e7bb5ffeccd44d834bbb}
\pessHexLine{ce2ae86eaa7f6da9ce972cbed0e400957eaf99ad0f345bb893b4e00940caed8928b9effe262e061742812c2c6a6d5113d65fd2fc805f7feb56b2946afc52bcd42a5520629327d8932a1710e22e8186cb56b83b1c16618aa64a23031302db1371b47282ccc1ff12ffc6cbcca40c066798b1617602a7daa055dfc4ab8a4596e9b71859c457835bf2d02b3997da74edee1f031a74dac9465e7df3de69b58de99223}
\pessHexLine{788ae1fd799c172b642b69e0e19dc00f4af1c11fe6818e0f7317b64eb6082df4ac2286bacea41b3cd4dfa95df16b02c773547375f4fe59a945add0cc7f8b2b84ad225a1c7189a4709ea1f02cca162dd05d569acc62550d5d6f6462abdf12385d4e34ec51cb39e21065d00803ea4093ab322fc0df1d9a9688e65602ec6a4e64436cfba204813a4887dc0f7d2b579a9f77580ac91794d84049c5830a9082fac915}
\pessHexLine{0ab23978c2ed30c7eaa59bc542f341bd92a7e3d2ef0f44a8da460a8601cbad27439ac7ce8ccef9daaaf27c9f7746d2ab32be6ba6a2b18cf0508e3878ff1ff75146e4aa6fbca8845641781b7599bc41c9f068bcd3a17e6330f743511c222dc370e6f3cab523036d58bc23d61d147a620dab593276eadee4d10d2f631416179c44c4348a631c175aba59eee9d7466adf3179205c289f9bdf4d0996e9b6f015a6f2}
\pessHexLine{680f618b91e39194b58df9c6512a975c873ac3d19b033538a64d8e680b373063375673b4ea2224d39adb427a9ba8ea604e71bb14b1b7ea403b8f0f55815c248bca610e55d9867e13536cfbe362a671e0437299a7f995576cb937fda8eabf504b030414000000080000002100269dbabd7f030000df0900001e000000757073747265616d2f504553532f46697865644d656d6f72792e6c65616ead564d6b1c47}
\pessHexLine{10bdf7af2893cb2e96c6c44719995889043e18c952c00121969e991a6d4bfd31ea8fd95d1b437042c05783f1dd7f22f7e49fe897a4ba7b3fb4ab9558115d7667aaababde7bf5a66794a98344c6da504a518150adb11e8ef64f4e8ab7816b1fd42bd54ad1888a7b61f44ade1bee875294c52fdcf3e240683f69b138128cfd748ae3d6383c83e9068755dacf9e6d3f613fc0af4304e7b9c71a1a31a6dfca0cd1a2}
\pessHexLine{f6db16790d0a95b11368ad50c28b8ef0bd02cf4b8990967f3b3c76c0673b25778ee04918195b038130b4e6b93d474fe9e7c279b4c0750d9788ad639e5af3bab6e85c01afbd83923b41e5123e8857f4ab3b2343ec0c2d5a157c22ff02e25ea1eb5061cd1aa18547b8ca2a81a1c49445a8d1a1edd0812264a9335575289b6daa8bd66141fc455cbec48c67cad7a1a262a27240ea916ac21770c09d877638c91479}
\pessHexLine{5511ee582f6eab91c85bd240991a25a36e41b511c31668e349055a168a52b98face24834692ca8505673c8a38e4e7129a112b60ad4916d3f634c7385aee515662b1c44a5df24908c11530daea2bf1af6c4f961226eaccb0b775b87f1b2b4d8c1bb38a6de0876e0facfaf7dd8d905720e8ce0faaf2fb0678c9ce51dcf66d7e3b09acde1df6fb9d088b11a9be48bbd34c80ff3ec8fd0cb3477a67b6287bca90f3d}
\pessHexLine{4be1790b1e43cbf7d48a01a5153f6e41133494b0fb32e12bc6c6c6f87328fbb30e9445777d16a7692caa059ec10d2f6d086d87fa021c049d2c59bc5e14e82d68a6ed498f7242f9647b6bc0d2156f5b3981236bea02c79e02fffc0db691f982885010cad4c1d1530ca7f392670b25f7af82e83686bb2cdbf5e73f9603a3f86453436f885204bc4222a1efee5c93d8f828e2d2ea4d556789569c0f37c95c9ad120}
\pessHexLine{1d0a83e981f07fcc93245d1d10d83e396337f923a2a2392cb78fc7d5e03dd2ec366d7d310bcf7aaeb6ec5d64c30ea2611b2e1dd9643745f3fac5c2358fe19593788c6f8c9e860379476f49bf1999756b116e246423a16e9dc6cba2a61a83e959bb21b23cbd7bd0dde03a957935d04599bbb9b653f9e22399c4339aa43e9d6fdabac7a260cfd63122933e904d78089f0e9e42881c6e11a385d558586be78cd3a9}
\pessHexLine{201f04b44a899ffa0f1c4005d7bf7fcfb2e7cbdbc0ef0699decd8fe58d546cbd21d2d2c215413746d6393acfa7388ee9032497c8876f3edf0b7aa30f2a43f6e9cd9f809fe956e2b8d0c6aa93ab08ccc6370fd277c6ad97f57f504b0304140000000800000021004021877fb3110000e94300002a000000757073747265616d2f504553532f4669786564507265646963617465457865637574696f6e2e6c6561}
\pessHexLine{6ecd1c4b6fe3c6f9ce5f314551948a69aeed3445e08d8baebd1b34c8c609b2410b64a12a1439920853a496a46cd969801e8a20bdf581a2c7f49043fb0b7a6fff897f49bfc7cc70860f4bf6e6d11c627138f3cdf77ecd709745b2cea4e7add6d32c8d45ba5c15652d3e7af6e2457856acf33acde71f47f9852ccf8aaaee9bf554e6957c92cd8b32ad174b9cfb6119c50072ebdcd3347fb691f1ba4e8bbc6ff6bb}
\pessHexLine{e946261fc865515e7bde2f5fcacdaaa8e458a899958c69a1f768ff47de8fc55991c7a5aca548645c2480b588f244cc10c4fe85bc16494ad3a3f25aac4a094f512d2bcf7b76296124227c640d608b526469558b6225cb085788a9cc8a2b915622cdabba5c2f655ecb444459017ba47525a2b85e4799273529a178c2fb8a3a9a6652143351a5f31c9e018f0a012d61ef328db2f40606016ff958c4c5429600d97b}
\pessHexLine{b58657b212eb4a8a7a11d5228e56f5bad4d042f1c94202f83ccac414e49388455489bc0012a6695d0279fbb375ce9c91b3591aa7328f89e4655af16a001c95525c1565b2df5019a3b0ab405c01270c36a20466968957ca280142910580940402f2751597e9aa7e2c72587f29f7e74093004601f6c817980d125a45250d47d7b20cbdfd479e97474b59ada2585a22fe48cba3d1060f10cb4515c39f449ca6f30f}
\pessHexLine{09cfa2acf885a39e4fd3398ac1197b962b2570464f8b4dcffad3b47e9224295231a4d18004bd7901ba2993a746953caf92f5a458110797d1e663193f952b60e0d1c1c141ebddaf6454d6531901aa87f81a2680eaee8b679751b6462e15b9142043124c20e24554ce9102d2c64ce6f37a11886a91ce6af82333d67e52f288b047c5030e27722610a2fc0d208f362b8ec57304715a1499b8fdf22fe2f60f7f13ff}
\pessHexLine{fd3bfef184f89d78391627bf10fe41200e47343015c7c7625ac1283ce27f99044510c7272db8d34abdf7fd7406ab40317271247e0b2f42c657c80c94ed6024f644191e06f0bf23f8d9bcde136f8e3c0fd615a09e0c7d52acebd5ba16fe14656aa13e8207bf85004c198587e2a44f1f429a2b18cc89985e03b2699eac996d348caa4e14e769863c2867193dc6455e013dc0827481e3153825904e762d5e3a0804}
\pessHexLine{c3fb06b074dc260d047b710fc28ec4ed1fbf116f8a37784dc3b4c31130f96857aa087b17f1f13dc9445cd5f6135c3506abcfc005a17db012a353cac1359660c719bb6059fe54fb46e586c95f91038eca0a5994c7d99aac745a0061a4e8e0c2c023575156196d06b8531832dcf97c051c03edfd4273d1e7ff7f94a15b598d46a4e5aeced35347f1033121ddc75f4af91354fe04fd2058a16b02b3b4446b6a9b81}
\pessHexLine{8f33c33aba80d0a39834b20d47f2a23615e04f79655216abce4a9f3603dd066c10025a0f0fa105d108fe40e548faad49eda7eda9619a9fb0bf1c60de88d16a6928a1e577686048389fedd027c99ee2a0f36e19adeeb0d1ae22abc5739983db8730893a4258dd69b20932b5a3cb2da4036170548a0dc89156078e076a59b06627d9f077cf4cb6fdc30365fccf59c26aca9efab18347d89991ec253abc327b8ffb}
\pessHexLine{d8ac947501262b1697c63494a31bb60b5e0063e8fa7aa669c2900746bd8938c2d38182bcf7ef0262b883d0fca49f69620ea4cd4b0732853ca0f30e335528bc021c6cc0776fd5b84e1b080471a4a4bb68cfd100927ed5479b8246ba6541b963ed91ab35fc9fc14ebc3c8feaf04696c5049258bf85d91b5bb01a8d15c4bb2cd140e858223d56eba5fd6807200189f11b5e0b638fc205079f9e68f1f25c7e0ad488}
\pessHexLine{d5187147dd83c4139c814ca010016b15fe0d4fc588fc21e76dbe0e1c231539805b9e9511394e0df70bd7790909a3d91e12fd2525ebfeb4d8bca8e50a426e9a876c9723fa5d16573c58d590218a1b800f0542bcc09cc9b2534c0f3158e10f9d4aa9a055154b95e938012bef8b3bcdeeb442c71b029137495aaee11b0fc87cedc693fbb0953d5f4b42b8e886e307bfd1ebf98dd1cf753e2bb2a42d5f77094c2baf}
\pessHexLine{c4cbdb2fff34281a4501ea676294131eaa5506c9f73b8fd9174ea22c536acbaa40cac9bcb706906d412bd68e3b3c6b058d6f8b63ecd28e5a41c212f09ef530182c2c67d765d94a2136c1b2f49a09a1dd3dcbff9e08f414999c4059329baca058f6c1cd01ce6902c19dbcd33fb00ab81f924312ef951bfcfdcfbfdd71214036f388df40310b85e724652b5948af71bcb69518023b26d20b9a52dfb308b482d25e}
\pessHexLine{a98b4ea09e1b0050275f73bc8d8b253032adc89d816a4410a36143aadfb0e843af569710b5a1c635992f01b40b397440ba8473935c2baf3de8496b2f90a5a0a83d455d6b1308dcb9f809d57117261b55b2f46994b42e1f516ada388cb72c57c1204d2977819e483b56bfb35fceb6cfe3943b5eb0eb6ae532176e1a9337be1183949d0d56eb3886e99d54d0dd3ab0b66c657b8a00ce63b6a37f04e8bf0556485c}
\pessHexLine{fe5e30076c1f6b25444d5961c6d9aef8fd4633bee92b8a60b8bf1e6a7a011394f224e83609227c1101df86bb052e4e51d5df3088807bbd6d02bb982150469f925e0247bda535fb4f1795c4ea1cd09bf7b13f38d42a485ce16def1c44d4282309c65125d98998c0a204ea601418345a7ac874b31a7e5b54376d0527657d18e15c36381b8dfb38410859dcb8d2e9ef36486ea302e6b1d356a9f9b47a7c07537bda}
\pessHexLine{1696dfc6964551829bc7ec4c356801b7fd48f7022f501c5275e712312b8b25f57b21dc2057ec7e07060bea5f18d70d8b2d73fca82ce665b4745b11af6b82a655b1c11f9b96096a6d6ef92b23f34d5f67a34f63c2c39e6e864d1e64ff9baaddb7d8336d0b828106ddd3bf18e85d007463ec2bc53ac344d0f88dd1773b49b271d2ab36cacc513668e5cd788fc2eb978eda6f8694deda2ed0f07bab64a5f71bcb07}
\pessHexLine{f42e0e1c3717b851b4e5189043ec165e9f3f56afc13df69155b12e6319aac9149af5c23d0a78eae96e3ff21a6cdd8acf705bc2307dc8d5dc7f23b3d5c6b1369d48ba56c4e2493a09436380236359260957d60554188b722a6807672b49d98180c0ea0fbc46b1eda4be4f8c2fe4062f9f1661fe8c5dde4a4665bc08c5b3086a59ac9c96abfa5a4ca10683e71454093c2d1e6b159e4ce70b3ef750676ca438d531}
\pessHexLine{b95b3ee5aa2592bc4c935591e6b5756087d9749404a2be2a3c2bc9a6c43a9757dc74b6e687e24364259e6295b286341c50b8949877234e08cbf87022ea0551213e3f372d3f3ac53b16bfe645e8c1cfc1e6a0769f4bced1bfe1bcd9cf0ac13d2eb2427fc1a81c0b18dfa3376877e79855366761cf8be262bd0a4182ebac16e74ed7019226ac5668e98938e0fcc9bffdfa9f5c961edc7efd2f151c30a1f2b4cf06}
\pessHexLine{a6c1a277a16a3b47e582f9068147e228689a3fa484c7fa857887b1e7ea2e492f27594d159ef071605540bd3b9be4724239ec221f59559f2e1c4857002d838bcc6bd00c0e20d54bc08ced0a2853fc3b51530c6dd49880894019d1f736c3a694b159f68eb5ccee80c80d19942d49129f5a068cf015b98c3e216cca1e642d40080f43acd63681504f60565389952ba344a318ce2cdcee81846f8b83eb73426adf8c}
\pessHexLine{edd3d8b7819e6a47a1794d001e6c009a1e83d657e03626a409502dcb4d14d70f143b2c571e42c72a8b6ed33dfa2eadc95389c8a0c871322fa7e440b1b36383ecbf00d23a1729c60dd2d9743cea05d513f8f0e51a194bac04bf56008fcdeb09cc70422280332171418bed26fbf47ac221cd7601ea1df0bc5a4ff998d80d1b2f2d36044324ea562d76ce76991f40c28b2a30075cecdf1a4eab57a25a349374c6c1}
\pessHexLine{582ce42bb1c8ea06792e9fd443673523868df8c6541fa09ba623bd7d8f41cb1bf76b35f7f7fe6f74da3e0e781b9b83bbda82e539feffd579506bbf0585b44e99fab585f3355d86bea66252186a7bf7a67d792f2c0655b737cc0c6ddaa43f6cf8f754ee9d339a21c53c80791672aed131c0878512c792146dd6c6d66d121bf78c270e478236311ab9fbd2f40047b295222eefc80f9c032573257bdbc69b9e4ac7}
\pessHexLine{abdd41815eb73247075d9e4dc8a34cd8af0df20f40c58b289fcbddc818169eedc0a0685978967b70d466ac5f2b7d579709c599ba6c779ae69e77095503dde0eb3fbae9a9bc3f2fe1e9d30f8a44acbe6896fb67307a26cb3a9da5506df8007f1dc38f952e8d47a21ce9c34bbe5607b8bc486fa46af9b78f66b654e6ddaa9c8173930bdb20fe06209f161b40adb91a179294aa3efc4623d636c4a4dd4af1eb825a}
\pessHexLine{0d9b111785e7857d988145551c65994cf8ee203cd251d2b1f8ec2ca41b8d9fe114a71c53171d5515866776ef5bad0b3a1c3b0b4bba9617e2ed3c8d5cab56bac1eb255019a87dc20a196a0a04cccc29696b9dada9d9bc9a66f2616cd21cc63ac7b107107028bb3e1aa95754b1b80d02dceca2dd376b7a30669e7f811d338677d140a5624775fe8cdf507c318db23eb6b06b6873506f7ca68f5dcd323553f88daa}
\pessHexLine{18156d0e62b5ad6e83ab4bbb05a236280dd1d90bb43264a924a8a350e6d0e2000041413352c7059e9d440cedc00509fb2992b6818c3a3b81b8df82eee994028f909d236f761989d76ac9b49880600271fbe55fd988deaba5f5f4941e1750cb361dcec0dc93505c08844dfd84ad6bec99bce481fb8ebb9ac30dc407ea0dfbe39f61d7b0edb4f4bcee29b33aaa68ce81b5acd471eb7dfc5c736d05c5a500814439}
\pessHexLine{e9e31276e01a7ba83cdca4414441f5dccb492e7adaa19eb43decdda8a8930d3e4987c0821d2bda7e6c76b31c114ba5ed85102e712f20d41a5d5447e42d5179568adb7b34ae0fcd5bef1e3747ee8e481fb72e2dd927ea1b739eaea9d19e8e49e9b8b94e22dbbf67e7768f6b01de9695ad0baa7ccfdf8418eb6b00d5b484202437c09538adc1bce4a69639762721dd41a5c3cee21a4f819a9bfc264059b7f93137}
\pessHexLine{43b135373aba91ca4ae694724575c4eeb07dc5087b5af82d00b0935785c5ecdd5ce751dcd36bc3c0d3c841bb6d2663f605bbf86a0bbea159164938435fe2df7ef5e7a11d028d1680088f30916c4db06294c59a0937e8b632c81fd8d678259bdd2dca20ea0052609ff444816c97d036521f6aa4c6902d3f6b6d17205e21649acf32b99cccd0929558f41870b13386226327afb10a5ab17bdccf3076cf5b156a07}
\pessHexLine{aeb0af6e6b0a64d25bdd37950aae0f2775044654920f0df0decf7aa995d29f00aea9b8fdea2be1ab49eb3cbd649956d8edec932d8840654b4e6cba43712d0959b850e21968ece2a84c26b83b8dd4d72bc94324b9bc5aae33f0d113f8c3e26909977d6ce55c3772d461dc41e34edd403dc0253d37e71ba7a23e9c817578e29c4a706ec54c483c41e11b451dc7158af7eacaab563286ea22e66f79528a92c56c9f}
\pessHexLine{30c3931018c925b840eb3c1b3c5bc4b93879324ed8a1f6313550f399cb762dbcc2ef8580b86ec1da1235cfc1c40b72f6af7e2fd24017830f375bae6ed47752bbb8e01e0a5baad622e8649bdbb1c83ae9f17aad05faf48cb88fd5124625147c73a5802be67821e38b80be0c8af5f76d78fd4e7d60f108f6f49444818e80caa8e69337e71c2ee04f85c8c0f62106be5a0382f5356fd1145b0018d4a429b6b63093}
\pessHexLine{9d8ff9446d17d68eee4839f5ad5be72586c5d6ec7b577ac80e90cc1d19ad993ad3dd7cbbcda0290c491f30fa1f7ad69d08ec6ca192d05a7d1e4331b5e979b82e6c14827412736b0226d53809894143e0ca888a4caa76a8a6f421c3af478ae7bc2b590fdfaea0add54d3c5d32f2c1a05335b2804dd5f8fdcad76feb57dbeccc4e379da399a1ef4c4305d3ecd85bbdaa74ba15cb6678a3cf48c81132b5a71eea92}
\pessHexLine{8e1973808c677f365c70117605fd00766cd5773a57e086e53d706e7a10bb75035c0dbebf16f308bebb47216fd7bf2eebfaeadf6edbaf9d79c1aa5920985be3fb6f31eedad54e49db0f6955f6e1d00ee91f355c5b31dce922ffbc655217969f6d677137b6e19d743bdfae97ddd25fb28a5f977cbbf8a52b5756fe868ff6b559fde5f1f72832be7f4b1ee27ef61fa6d50bc0ddba1daab1ff81bc79c3bd61bc8d0f}
\pessHexLine{f7fbff0100edbd0dc6bbf92ce376cc6c70196982d855dad78f14c3faaa3a837ad08a88c16ec166524ac8f16535e654ee051e57a6357dbb8e093be6612661d3ccd0d7a36cb6c94a969792fadf9ef956364f6bb94f17abf813ef2568b3ceed1f9d16652eb2e80aff81004ae271af04d105f79a016a94cb6915e1dcef797485a9e977a31e06d1cafd68853f98a7fd3f01dec9d0e0f284ae756ed39d91b0203b99c0}
\pessHexLine{0050cf094437d49ddf4de9ec20b65bc8dc41ed1cfc5d1f4927662a39f03b563cc810dd078450e549c8519dc32a1cb8f39f54f81f504b0304140000000800000021007c7898241e060000d111000020000000757073747265616d2f504553532f466f7572696572426f756e64732e6c65616ea558cd6edb4610bef329a6e8857225250e8a1cd2b8681448400f6963d90723864bacc8a5b8354552cba56d350810}
\pessHexLine{2445d11e5ba0bdf5d6f7c93bf849faed0f2952925ddb056c89da9d999df9e69bd991167954a5dcf38a6a968a90c4a2c8a5a2d7e3a3a3e1b71167e9115b1429971bfbaf984a52311b1eb35089d0f3be39e557455ef233727225c7469e79dea3c167dee7f4325f149562b394531932bccef22a8b4a8a73492ae134c92b29b8a4d29de61d278d4c55722383a32a9692e485e425cf14d307500821550e090a2bfab1}
\pessHexLine{2a958857567c06a1907b794c612a8a426473628a1834a48477c4af425e9634aff42bcb22a32574cc14a76c3ee71115329fb19948855a797023a2d98a42561478d28e0a5545dc3ec52234fe0ce9a59061251495ab0c064b5112fe4a5e30c9141f7a83479e97173c030eb9b63312f3ef0b8ebd5c969e97b1052f0b16729b0107cbc800e1f4ccc6d8f85ea3d65a7a2df358a47c4702bd0b2685c9c0db253da3eb9f}
\pessHexLine{ff7c47a7dff1375ce6b43cf33c389b4bbea03081a7a1e232c872b9205f42f8cdab3ca2654fabbdff4b7f18962a7a11452f214b126b7440fbf4ec00f87844254842a71b6201604b57679a10033a8627d91cae888c2f9154e0db50c1a6b94f55a6cfc7de4f4029126528b9021124cb4a882e8604246b9f630b84f138487990ee931f377ed3f52f7f20de0f3df2cfdbc1c055d20139edd7690542d2b90ee7fab77f}
\pessHexLine{e8fad7df691d7cdf48da60eb40e5259db694eb10091c4943633db8c9d2268880798fce7b78599f61a2292b1d110c05cee001fe8d0316e73c4b57746a44171560eba6af8f7dae375a0936b21953303d0bb04d7e66f9d082c42d01b201eddbfcfa581be82c3b51bcfddda32f48c49461fbb14e5e867d9ea25e1f371885ace425249e7ff5b571b8cdc31358395e157c0f4c9c884ce1914e5a9eda0a4536039465a6}
\pessHexLine{344bfc4f1fa1746252da4da4bf0365dea909a86a687b746014a0e25a80df29a721e05202351dea033f7d6cc59ae429bf8378bb0e6c7e3a8ef4755fb10f9bb9e8137028b91aeab4b3280a407c25c5ecac292b6ba96f5dd98915f8af2e45c8833aba6dc82c60c95227606928eae01f864c4674f2004cb59127a0ef3d316d97d276ba75d809bbe0941450e8f8e8d7d9d707177951a5f63eb86b722c9ecce5c794a3}
\pessHexLine{b6db6fd90adaca67b887f41502d01aa71238e5df9113365cedec5d016a1ce55728e8609147018a49d9cceb2cdfd15052c04a2a32949d4abc1b7be6ffe7cc7f77577f933cbd75bb7d10797464705d5f0ae8f8dbb700da66afb6baab36102622eaad51719539ceb89caf82f96d80d435723f9f0d5ddb87681fda55d0f5802f0333e1807a01374b7de2cd16462ea1c4452dac1b86eb0b3545b9a6e8033cec187e38}
\pessHexLine{576be479703f8b9eb3b4ce2e22f1f1418798c7487196f17920c53c51e4e32e74e6a1deebd919e34533e85518d8a49bf316ec1cd5ca2fb85c519ab3a83bc9295ae4f05a5f8a094be3ce8c61e6568495f318c39e40830acc80fab05a793bb270bf83987e7c4ccf6954eb4d460fcbdae8a135488f70bd7f89021c35a5656effba36f721f0a4c352536391b8e89bd13ee55743b322b91edda678b59fc151cce17d3d}
\pessHexLine{8cebb4214b1bd972a19bb37b9ab66686221fa6356b441c5f7f787f9b4e6fb828644377ede3ad8dcd163c9d775aa2a6cbf8ca820a565c822d36b57a266538192b833c1ea8cb9c0a3010a4a9476ffd4da13b8a622130361c3dde1ed214b84e68ec32ee927ce8c23844d292a9fb30edede2c354cb4e9b2e69344613ac8d9ab5895e9be82326666d5c675fa7ce7f6ab1323b87781cebc5fda7789a9aa4ff404fd645}
\pessHexLine{6c911c8d3bf6c76ee66c40abe5a623e3db9e93d5071daee58d0bcd344c2d41df4562387740a0b5ce957edb2c6f1d7e321ae24baab5116ce89ba771ef462b298f958967a34f34e6d613b5449bdde2a07ebb8d870e5c9bab5d021b406f33f616b701af5f26f9250c99427c6acc6c05926ddfeff67b54b0c5c75d3719bad1b4cbce350737d9b941467fe95a464dd60d62deaf8dddc45a972b3d8eae1b5cdfad52a7}
\pessHexLine{071d2d9b49e0967ed7a852d3f9f66cdf2a9752d568d47db03ba79adf082cb00b86d002d2f0255350f4acb9b8b67147d2366e47fbed7ba8bb2292009801bb65fbc48279d334a26f488fc3e88e5f09fe05504b0304140000000800000021009910951d29040000d209000024000000757073747265616d2f504553532f466f75726965724576616c756174696f6e2e6c65616e9d56cb8e1b4514ddd7575cc4c60e}
\pessHexLine{e30e64c1226810214c108b24236656190dad72d76dbb98eeaa7655b5c75684841042618540e207103f919fc847f84b3855dd7e8e270866d3eeeafb3cf7dc53535bd5562c44d38e2b5d90ae1beb029d9f5d5c645fb3ad39385d9ccd65d5caa0ad396676b628d8fb67b6759add81c17319a6951e6797b208ba10e28b2b5e34d6f335f5769e8b14573c1c7d203ea4a7d698786226e4b861195891b2d11427c15298}
\pessHexLine{3221542b2b1adb0505278d2fadab85b8c497c27259ea42b309d4385bb06a1d53ebd993354c959d48a7c3b446dec9bab7916f6b38d64d1bfa0ed991367825a5273a64f44df0a41562eab0a45bf8a72afa7eb72590f631e91c154fd9f167422382456a6303b1696b766827f9460c4c0c28ab6a4995741386692db5893d76c5a04ffc6a4dc8c4b7d686912d47ad8915c8065916ba4ed592348a340a743c67e7f5b8}
\pessHexLine{020ada152d9217d6079200c0732363ee4c8c1e0a611b36e40b3c147da9272f9b5897755e08236bf68d2cb89b6bdfe1cef0c51cf8c998e3f58c1ed3eae73f7fa0ab17fc8a9da5d935bd7ef716a797cb861fe0fc9936013fe9dddb6bbafa8a0bada2e7d92c1e080118ace3bac3382fa628b008ecf2c6de02d481a41b847af5dc2a9a0d69f07d976d488f05e12f9e673ea8274a3d85270d60ffa0b3ea5d8678bf19}
\pessHexLine{d26932271adcf190c96048df11bc4e69bc84e554ce99a608723c1c9dc276f5e35f6be78d1f91bba52be3ebb6ca7996e371dd9d82b4a2fb383da13e7556cb26dfd8a2dd1d30b8839a55dec112a9790885da8762706449b3759cf7f4ad86d9a30d3cab37bf471808232375722fbc19c2de81780d42ecf27db5e485750eab1da1f150076c24b87fd4c537600bf638bd9d1ca7480cc30b1cd0005567402ac77acc23}
\pessHexLine{a6f13796123b95533eccfcb2aea3bc8ce82cd97712c090a335de718f6c99367347414e201c517536f2032b96c5742d0bd825634daf1c712714977b0a9446859558fdf2473731c0b839d8cc7377b871b23f0151f4a6cb44b88f6355061358bdf98d34b020bd997f341ed28806b3fe7784a4f24cbded7fa786eec981caf51004e9608bcabaed6a17be45e3a0fc113e9e41927d82702b88c0b4d7ea528fa14e09b3}
\pessHexLine{35d777905a53e3ff209618bc8bba229990dbbb95b2b27b9e57ad5f4bc2be01a7b773674b8d511e7cc45573815544688073b347f97bd3e470cabba80794dfe3d89195bfee607fb205da268d06ce9e002ce1d6d8de5f040f9fae0120ab5dbc82545b74fc3c60e436e2cbc6df053bf1aa635fafdd59219d8a361f258900a78e514a1e86d543dc32356ea043d9c7bd7a6cfe7b7501b716cddcadee70d2fbdd285afd}
\pessHexLine{fa773fdabbd57f0a62f71d0c528119fe1778840f9f6c05ac35a5add4bd1960819b17f37b21432695ca2bcebb47197a2e20afe79045694f635c2b547f1e75094e49d4cbd660db723afdfcdf21cd77ff6fe95653080646f7dcd2ff00504b0304140000000800000021004a06e275cd040000600e000026000000757073747265616d2f504553532f47656f6d65747269634576616c756174696f6e2e6c65616ecd}
\pessHexLine{57cf8edb4418bffb293e849092aee3dda41287158b80aa200ed02abbb7557026f6249eca9e71c7e36cb2d01b87f6d803e2057807eef026fb24fc663c76623629145ac461e3f5ccf7f7f7fdbe6fc6854aeb9c0741592f729190284aa50d7dc34c968b45f479bee20bcda2a990abe82bae8acbba38227ac512239220f8ec9a6f4a55f11979b98a6343c920381d7d107c48535e7266784aa9b2fb72454ba56905db}
\pessHexLine{dc682b5e175510ccf99ae535e4e6242a32192798af594e19cbd75649f3a4d615ec46f4b5a14415656d78450b6532275eaa1bae89c934b06f3df321d5953591ab15d3c2648548589e6fa960724bdaeea8926b6683aeac05928a52b116d65bb0d8d27c3cba9d477405bb9d201cd79044ac8d490e2c42281a62b41452183e2a11b2b34189d0492d4c90a8ca348a51303a0d025893542578a4f485583d71c695061c}
\pessHexLine{9215bc2a59c2e9e9e3cb4b570997cee3062507ef1a9ed922e7f4fd94cee96a5bf2072fe8fa912a8a4b5e0897d7741604295f5ab81642721a6c680bd929fdfe334d87dd7f747e81ad684c0f681b8d43da44133aa17661326c8c5425f259023b97ffe0d6aa0f6920f1bcfbf1a79eb580ecfe772443ba7bf99a9ee1f7257d2964c54da4995c71bb63059ec136eaa5342fda20e3a37e8ace13ecd32ea9bec22dc9e1}
\pessHexLine{fdb5624817f4e745d83cb13b487fb1854d5696a0c553add2886f0c167efb952ad09eaebdafb06f22b4ac8b599acef66495848da30a1e04b032764058ed9e19227d43d75eaca8f318a2be8a6d8bfc25f6624999dd92c8f9cc7607604459cf86d8e379c59d9b9c1bdb5c4b9b7d67d961724a936127e2ba16fc84540bb8d3b23f4e08ce247d44939daf56c5baea94dac5c16d48e36160b82e8474a0c46831890413}
\pessHexLine{cd99ed53fbce37687ffa9699088d18e726ae387c0eec02664dac96318872cbb542a2c0011ad017291fdaa93372adea47444a25139af8730c9366b02ceb3c6fc6c508cd3eea46c50848f7cb1511bab4a5678b519c288dce3607abb007a43c4038d9514dc8b47663126bcd74b2b955462b00d06dc6d8bfc17881c20f9441546474f169c792d65bc39baacc8589c5b2722a9601195f73e9f62c39eb05a64ff34a9e}
\pessHexLine{d6bdf866ada4350d479e090dea6f5986e1ccfb49bb9ef00bd6f8c14e6f3532b606c51c7be11e0dda3c2f5af008e55ab13d6bd9ff2a705b4bcce47347f4c1d851e4d0ec19fb6c8e16c227d7d80be99f6076022f6fc4cd8d156d0fa4aa47633c8e4e92b3a6af775a0e6bb87a8f3dddf660e334e6cf639ce5133b32d12138007de82f68e0a23da34fec21d01c133e509b818cac9a83e59df661e322c4a501e301c1}
\pessHexLine{69b1ca8ccbc061ee39b5d8c609ab7067c9e404414ee8eed52fd4b56753c266203709b81222ce163180e454f791d955f34dbc0728fb146fdc845e999c0387a76503ce289f45ce97c63a9cf5439463cf87f1015ef5878c54ba8825a66a87d0beab5933ab1f654ce342c0599291bd97915134f76c9f5bfbc2606edf28c2616804665cb27753b3d5070b4437ad6d0abb1bd993f22d78ed0fc7fbea9ee00ff177ffb0}
\pessHexLine{f3edf0f03f607f2f3094273ed0b9fde0a5e3d8c7b8c6755df04e89dff3167a277fef34c2d8ebf3ca46f66f87b7e7dd8e91efcffab1aaecbe31f6ebe2548fd566b09b4bbbbbe8deb468791adc3bc7770dd6b3bd771d656defdd1b9a47329e79361c231b3e3c381aefe867c91f504b030414000000080000002100ca1fa41de8080000ed1d00001e000000757073747265616d2f504553532f486173684d6f6d65}
\pessHexLine{6e74732e6c65616ed559cd8edcc611bef3292ac86546991d494e02048ad7886d490802c936301b5d16136e0fd9b3ec846c52647347b3810123080ceb96040be414208700819f40f7e4be7e877d927cd5ddfc9bbfd52e1c2039484bb2abbbabbefaeaa77bb23cae531914f5225511a9acc84b435f3c9bcda64fa5aee4274a6f8cbd142649d562fa5418317daeb4591772fa893affbc90a5307959ed91ff383d97}
\pessHexLine{8b520c44315fa671d0cca8646454ae83e0e1d10f821fd2af72ac4e89a892a385d294e599d4a60a829344daaf14abca946a51f324cac49a169244b950a614e57a4a2c57e5a91356fa9c4455d55961a55515084df24d817d95a1ba804ab4c86b1d13460d661665be100b952ab3c6bb306456b9dd51e9c8d0efe4ba0a4a19497521ad78253249a958c8943756152d556a17b990951570ea93d2456d2aaa2b19d362}
\pessHexLine{1d9c0da09e9ee7791cc2d83083aee1b2ccb3d09b7d360d8e1e0681c636552122e97cf44b58f6b2c1252fa4a62ac29f98060eb103439f063ad7519e4117b1809e2df2c23844259da6792452e85b19a12339a74f53e8a4f06d0aab8aa7325231cf0d820b512abbcaefafbfa55774424fe804a478f0259d7a7ed0f5b7f3eee555eff9641e04bf38851ff20a5bc47249ecea5182355ed1cdd77fa193318d56eddbcd}
\pessHexLine{1fff8677c33b8cf11f5ee9c931e3481435eae159be11f0d1cd377fa68b09a925257441c764d80f9a5678916925e91120cbe0fc9e32303780505eca8c1509819296e7b7e993f0879b6fbee2dd1ed1cddb7ff01e3d3da111f901b62ec1b0d9a9b7288a744d50a792660aaefafd31020dcb1c8a8778ae405a13aa65451ffefc23aa1067a148d3a0559c27629fea16b59d5a0c9299f4f43a6e70639c762959eb659e}
\pessHexLine{c63c032fe5cac2d7e80b4a657356114a6d291456af6b51ca3be9356a151bd36fe8033ab6836eb89e0c5c5c437576b477724d0f7aaede69096b897007e4a7d8664245be0a11e593be07b23a6ddff11ce2db7cbfdd5b0e8c727d5e52b94c5b1fd6d687f79fef39c0aa9fb242cac809c9d7768909f117b7588b3e820bd1cd8ad3a800d42fc40af108dc972dee88db0df88ba99b06a95ad3776fe9f8a306ec2554f8}
\pessHexLine{eeedb8234a4f9669df20ed7982edfcb8573becd97e1ba29b46281dc377486a1ba63cc38b37e20b24277c895c7a38640f58f38c1f2d61224f14b62b02758a29a76008dc421c368f2527d650b01bf93332326e4cbaf9fa4fede6a1f30e322a8f3ad73ec61354926f0c54798fe0762bc9d80753a862247fae514340920e905b026d9fa79be0c352eced2602c77b4270d446dcb843afb724afe243140f3d9a6ce26a}
\pessHexLine{e9b191311a303b2adf39d8ee3cd5c599ab245bec2b0e9ad6c3827b9923d789a08cc6a28cb9d6e63a3ef2fd0008a332817abbe465852a570a348cf23455152af291ed4950d07d0f33257401fbb880127c77168caedff950b17edd5bcc122be7be5cbf6b8459632f5ff38c1ae37f0776bcfc7b90c02f765f2a62ba27e3a8a3e1851ffc11568617465d3973256417f13a866c4716f3251168f39222d712c6f6ed0a}
\pessHexLine{1dc250f4a4ac25278fc7ed064d96de972226bddcc8597425d579d252148a45416bdafd03ad8fd256d08e900359d6574d5edb81d424c306c46ed371cfbe1d81944a36c08ff683f07da52f5ae9c53a8c44857e2191af01b3d5d30ffdeb1d9a8a4565da0f839c8c92181ab863e25ce6aa221ee6adb04e9546d76a1257437d9bc7141f55afdbae8fd118cfbb2d1d0b220680674179bbf0d24fc087a5696202d1c07a}
\pessHexLine{23707a1b7070d5ae61049003d5059d42bc57c07144e0334be24810c2f87b707c03981ef2228e437f7e6a2cec0a520331777183b7b02969c3fa0d4275df7cd7d4815dc28ede29e1f433b802c7b0b56dfe393d7e8cd3170e5e389021c34a7ee6cc586b859c98b94315999cc7dbd31d8e571a6e76e7c01461c47971789058c1bdbf766bbcb04b0c72a37b1a2176fffd574e8bab4496122abb20a44b86b00949ba9c}
\pessHexLine{3ea687346a4ebb11a7f1932e6bfac0f54eb6536375d13abd8dec4660fa181cf84c182c54b55fc3de4adcab752ef4b4e34d9fec51c266dd4703b7dbca85d363cc4164a83f2dd432bc94656e257ddf6507d97538dcc521bfcd83fdecb14d4cdb17db35e12e3050574c09b4a32d035adaf000c312f17132bdf9c35720b5b5cac9b94adbcf825bdd9f6744986ebbd336b3bed49d6cb638a36d2a9c3056707b311ed4}
\pessHexLine{9c4bcea04bebefcb69afd739509996b6851cefe547eb948da6b1c9fb9bba4d68af375a2819c60e6746752b0237bfb59d760bea6ff97a255caab232fe92e1de3de41d01f6b5dcc6c16a08f42093dd0a69afb11b72a3ebcf4c6fc3a67998ef6835db1eb36dd67da3be8197ebde3c60fff71dd71d1d37dae1b9cd46ecfdabd4f7e8e09dede1bceddf395e50adf94f57ad4b9bda473b9ae8c2de38406778869d6031}
\pessHexLine{df9db26dfd9a610525527529ecdd224a155ff8c54a9ce75aa4a85b71d7d9db7ededfff41e71732cb04fd74d0d63ba2c57c5577ffc01ccd861c9b592a7d48b3bdf755df1fbfb858ce9af51806ae5bdbb460d1adce8567fed7c8f9c1ae5ee92163f5600f133b2aba2a6cebf29e4ce0683372d63377468b35a11f51465de01c31763ceab7f6a1c36067c834ebdc356e926cd7d27d7cefbfb887f15038715f8931fc}
\pessHexLine{21e7fa11de4ab94c112dfbba1ed7de860e6adf2e22ae824ff3ccc187a0622ed8b0e22b72fb7b800f97299de933f4aeb5365573bb8e5129a2846fe983a55ac8d2c6e0d9aa93c33ff9269255657f2600e323d6276ae2975bcdc8d4f6fe1b2b069928485538ba17a2b487f532cfa0003e9d4b2d719cf3fde851f353034efb463231ecb57d13d9c3eb7d60d788df1adf2e20f85e7333caafaf8681ae37635bbb6272}
\pessHexLine{28e65ffae4e0b9e0673c1f7ef545a94b247ef2f5d5a3ae4c5dd9ba75c553a1187feacdfe9fcb303326fbcf0e047fafae1d4c469dd29c8ada934f3f2369ce4856a31ff7d390768dce0c70fcb39d07e8a0d84f0e2bb6ab8d6a92953b68efff35e9f6fcea2476b66cd6924302ab9ec0803c7d9b67fbd2ccf5953bf53c27f0329905f6f079e834831cd1132226e4c6fb73f7ee2e182e7bc78de16f3cdebac41a7887}
\pessHexLine{292b4ef6ed1427b6a3bbb6f5615b6650e85d0d99c16edb7cd850b104efcf1bed595c8fa7fc7b1ccecff6bfed9f08ff03504b0304140000000800000021001da209e3c70c0000f334000025000000757073747265616d2f504553532f48796272696442696e457865637574696f6e2e6c65616edd5bcb8edcc615ddf32b2ac8c2a444d19a4156634f104956e0408ef5181901224ce86a767537a7d924c587a667}
\pessHexLine{1c035e0481b30d10641578e345f205d9277f325f92fba82a3ebad9ec1e49b691d1c2cd62d5adfbbef754d1ab6c5a27ca71f27a92c4918857795654e2d9e3b3b3e0d3ab49114f1faf55545771966e9bf2894a4bf5209967455c2d560fe374e7ec47599d566afa491ce10c595c3dcaca6a90ec995ce5892a1e65715a3aceaf5ea9759e95ea5ce8f9a5222a8ef3e1bd9f393f178f3220bdae6a99885456f11b2526}
\pessHexLine{712a167159016f0a083c7ea38a2b5112d1a948e085884b51c29ef018a75526e2aa1432221253cba298a85956287af9ba966955af9c898c962a9de27ae0ad82c158029540bc5c28e02b01ce80668b064c2c5425e394b612154c4b949c3989bc14120815aaccea225222220d1565207e1bafe374eec3ab0b16d4a799204e9ec30b91c31a55809840cc01a99498c5695ca946649aafd6209180e7799c825c2b1915}
\pessHexLine{99a80a19a9403c80edd208185362aaa26caa8ab664659de749cc0c7f0996656f78c813befc08f685497395aa028c711917c8d434836dd3ac726459d6c092841d50dfebb80245826c5301ca04c6842c2631b001ba01414053a0bfc0b9f7a1e3a4204a99037f6d1fec389693e52a15e422302eba2ef81968b43bf252e64a9c91991bc76bd1b013d9dfec3e62c3b75fa2da36879f2dae4a1020619afda0714a5585}
\pessHexLine{594e145772fda99245355112bce9f83efd39ce54cdc0cc51060e2abe4ac589b8f9d3dfbe16ee525dc1ef5f8388a9b8f9f35f61f47b4fb8657cad780a3c547292e0d3b342e512f4285c9aeec1ab6bb3d61327a78e10f14c5c076fc0053e164402dc26156e9265cb3a17b815d3a25daf3d2f80e899c23221dc590d1e2b4e7f4924c429fca6b569962aa192123c3e0353bbd7bea860631ac1771898f7da3e667d2b}
\pessHexLine{8d927a0a8ed28a37f6dd7b1726c484890c76cca91325e052a865a3a9ab0042be80872a5565890e3b9595f4c5e52206319a804a64bc826d2082f302d64d9d2c4dae849c4194216b6555d4e4146256642b7258cd2e7a2e902a02016ec9d36aa0a20340b8a9b1c2abcfd5ef1544557a0e9bab4281d6b6988e477f073e8349afff56fcf7ef488c2785595de535ceb9f9f61b50abdb5e78ed0547600432134c67fd3c}
\pessHexLine{aca77355314330d8f8887e08c94b68f8e62fdf8b14868dc36d3a0ff1d470f7947d975f229f3cab2111aad7cc2a7bd0b56f69eb016077338c03330925618fe4d9c8320449b418620dc4a2ff62a8bb1dee3ccf2eee3175e11ba2fa599c92739fd1200576c01380ea838a9dfe1a9dde3d80752f88cb3308064f5c1023559d7f51aa2139be28e51c9de5750ddebc639e9197e753b6b0d180cb1a4f3ce13910f0e2ab}
\pessHexLine{66ced3bcc491547ced3810b950cc561d02e165562c3b54dc0efdd40b680692003a139479958b57ed493eef4c13cf31e7714cb13c9213e11b59c4a4a726c7b542c735e9e1c486183819494b454bab46b86b90467c86e5db26bb2d8ae378e2d497406814325d921ab01260200558f96d5491bda598a0c521a4e2296c24295626407f5d6a2a3adf9ef68a40b7a1097266c612d79205e82ec4477004f438790747be}
\pessHexLine{1e3b1677997e70ec71ee7c98550bea15806012af626a257032752d5cdea9a951e499203dee80790b345d6658649513538a5ba9d4362890ddea023b1196063227ee412d442421735396cd8d429925cc81688abe683f0d6b6ced2b7799c18eed6b0e13379aa6c9d05bc5e7aa39b03b70cf09dced7875f72d4519a56e8833aa57af7ae4fc4e50f8bb35a0b9f5db1ad063e75b4403975a2809c67b62fb8c0517345d}
\pessHexLine{8eb6291272df3159e889775badf07af758dc114f40f9471efc18d6d2b1d5d2424217bc18f58346b06dfc3f11282333793ba7f4c88d5a26dba26d212bb1c0aabdaf65cf61729a60e4c36bce0a18c2336ae6d151efe5322e741780a14c8549516248b11d49b55d25f738d0d4212e70a0d425982a12c04158d1a04fc39e6d95439fae7dbb2e1142540854407a6cf62c84c1fa574c7b498176a07ab435277065320d}
\pessHexLine{52bf388d38c65d6bb34ebf73075e07894ae7d582da1166ef0571b71fd9e30e8d5e2c188974811cf36aab80f626ba72beb57c284d314b1c07170d94d54b0b1d366b2984d51fc4a5e7353e6450f2762cab3b648c00047604f618595e7d60ba7687c174201e9337b5f0ae75acd2d426702fdbdb53c343de033e87e5aae64c8ebe44dbb2925bfa7e8145ef1261cdf306fbc4c0b869a49f1b5bf4e057d0c039db2a32}
\pessHexLine{31ac4996ac2d4cb6ec81baf5ef1754abda357cb3009965940256b2327d6660150108999cf48f8c96286a21910cb21bc80ae0889b03e4a03ed7aea21e17ff5e050d26b2fb1f9feff246da9f70dbe8d67a13c8bf39ed6fe4ef74d16c0244951ea7c70c0967841d9b251d34e08df0ef8b40bbc999dec9ee614a34e2bc00dbee20c9e6c75429ce0dbbbb4211512b8ce9a938b9114a77eacca299d988605bf40db9bd}
\pessHexLine{5673607d379c25d9e52d1dd86d22a0615e3cd77b7a0191ee37a063561c3ea60bec769f4b680b41cb6d4fb70a4290036cb40437a4ed7a3e1de9c649c3b7add6edd267d7fae2000e7dd1dd138d1f49ac568b08c1cb8eb8851a3d1a9298655b714272460b99ced59e4a1721fc3b3d60326d515c361d8385b0be06a82f1444945a371015eb485828a8e7aa64e78fb2745e8863fa0da1a8d650b3f905a92633d2b653}
\pessHexLine{008b6a354078970f0c7bb18b683a0468de6f1649c7541e43704b88f1ad3edfedfd86ec62c39adbc09db39be60fd5d66106299c6fed9de9bd7f1074f3bb0025e45a8ce4415f73b92df49bf679068acc0a0af77f600f3d839ff749387ec321746096e0350bca58e8ecee68f371576ce6b9115be895f63c800400c675cc6bc1ee8c19c9304bd99398ddc8a7238cb4134ec3d30033841c5ae5c24088bd1dcfd49363}
\pessHexLine{4f8bbe6f4e7edab739d3e8e013ea47d96e76ec358d9132602cafcb451861b38d28a11cca95ef36dd917c715a1599e0ecd0da727787e0ef99e17cbe6e206ce66ba3a11c01b416219ec0facd631a27faa9ac57ed97f8482f1f03aea902ba26813a309d86d7aac83803b24ef16cc9bddff2937d5209549600351f42664cd55ca76426586f12bc6d3c0d6dd420bc7ee179cf96690eed42ddf3180b594641c71d0bde}
\pessHexLine{de769af2a805e9d5a6d2df7d7873dbdf91b663165df543debf1ddaa3dbc23eb6257d0f7c935a7aaeb3054c99cb4e3792b9588ae7fd1b8be7e76f8f9adc615f5cc56bdcbc92396318fbe35911afd4a7b25c04751acfb2826eed9aea07dc7a62e9b56e9ff00a4f4704232f968c40719d6e9cf051178132e342bd8a519946ac474d37b43f246ad018cef72c8ee84219bd0302b1ee29bd790196dcb8de0e400afab1}
\pessHexLine{5d048b9974ee2e7733abf5be5dcbdc46b4b96715739b81171e9bc5ae0ca24556aab455f2d07995be21fce1d4007f011ff3087789417409647ed1c660dae535021bf37bd7448891542f1880591d58d25bba8997ece65b908f5eec8f5971d7045604a7d5713ea96d208c8067141a21e8f8d0ed0436a2ee683c794df4f49144cb3d89abe95e258b046d8398a3368861873b809cf6cc738baabab05c8fe3515adf67}
\pessHexLine{0e68dd77b856af43bff9f69b3554c2e6200fa92cf142cf16881fa185bf7d136fae547dd13b8d6904c33917feb6765f5fbeeed9cb5fd85a3970f0d334ea44e064473cef6ed1659e83538d859a75903d569053b7177027a703ce343a98ea4ef4f1cc0189b0d317ed11b00d5c168cefc3553665a831bc357e333054509b487c17d983f81a532856e0b63e3bfdf0c675b67fcb06b68d4fde2504d9d748fbe0836e8e}
\pessHexLine{3dd811ad2b3689758c864ea95d2afff9f7fbb4c0ed6df0deacd0b5032940437bfedc6638919afe69f3986bd98a4c53af368eb37ce23c2c2b59a9b0cc553490153008610ba3063ec9db72326592a3ce8450dd361abce6905c17b2104ad015b177182f7898a56b47a835157adbb00a50c59eeea148eb150c345fa3bc2d40896774cbb7141f775945c0eb183c415d1a9fb5f2dd5bc0e558268f4022cb9499ff1be0}
\pessHexLine{ce147c5c79f3dd3fdda1d5619e950d052f48d50737dffd8b3358af5af5cee95f984f3f03fb112872b3f4b0a40101fad46e0cb328d858313bd8ff0f76abed0748fdbaecb7566f9eefefb17ea8b5b18495b8dc4da7751bd30112ed796d0080dec9cdff3667a248b25c2cdb76e18e7fac9b6e2d1fd581e870a0e3bceb3deeb8cf79b776b076bf0c7cfb2372d1a9799ec45518cff0f411f21ba7900ea632ba0bf5cd}
\pessHexLine{05ccea34d3a87ff375cc8116d0cb066c80b78a0faa0abf51e858c09d662b04845d3ff2b62a1ff3d770c098cf648c0b8d296cf31b1a1a3c04456c6ae8ff143e34f13e2013e768440fe302bdb31b899f3698190c94dd60e6c7cb309d0c426dbe5824b2a0af5c37b2c98e7684728bbe2c69ee4780c2e12001237ecb29b718e957dbed7c4eb7348d03ef5fbb6ccf6457981bc48ff802d1eb03997ebdfd018ede8705}
\pessHexLine{3fe42ae590823e7ae532d9d8b843710f9cc49f490dfc0f24ff03504b030414000000080000002100770fd23a0f0900006e22000021000000757073747265616d2f504553532f48796272696442696e53706163652e6c65616eed59518fdbc6117ed7af983e85ccd98c7de7b6c1156e7bba3848d13438df250890832cacc895488b5ad2cbe54917d7401e8aa27d2dd0e7bcf4a1fd057def4fb95fd299dd25b92b}
\pessHexLine{91966c1fd03e4486ef28eeececec37f3cdcceead8aa4cef96854d6b33c8b215b95855470f1ecea2a1a67e28bdb99cc92318b975c2497bc2a6a19f3aa4fd8489ee7acaab298e5cf363cae555688d1e8b7d77c5316159f809d56f1d88c7cf2f06770c55fd55ca88ce5906737fc6155b298c3aca84552c1bc90a0520e2c56350ac485507ca31f67998034ab5421335e45f0f093d148b01537b31d835a3b22c7a21b}
\pessHexLine{263336cb39bc3e8353f8fab6e46fe0faf34c287c82b3c968846b1692af80a96235353a8312453fe3a2e2084bf4255bc3590801bf41db2b1cf9126d31c367f9028d52e90ae5be9638357a4642285ca3dc37155bf07004f80966194e953c2e64422aeefef477144a49aa8eae68d131a100ae5808a7662e590625d8f5eb7068029c3e85792d600a4f7f0d69dd6dad94bc449f9add4de79944fb038e6bb738fd8f36}
\pessHexLine{18a46405df8b008fec160e0201e7100c29c1a04d8c1008f14dc5ad7ba7f61f5a4706a4e16844aaf745526fcc212e8e488136c2968a2d20afd8aaccf9d06803f3eeeb8bf456936d34aab89a16a59ebc629b2f38936ac6192270fcf347f471637e6d5cf106fd63788ddf2dc321388617b00ec32e4ee286d11d5681803ecf9e42e00a83d8e38fbb1ffff91553d1f75c1653b46bfa00bcaf773ffecb21e25c714921}
\pessHexLine{d898b0696332b86462493643f0bc0d3295e17e147e4556c3f3b037144d18a5c4eb80428949460092e90d309b6a700fcd74d2d60019a11bea921458859c6cab1a75d192df6a958ff76a7de56ac504296f0fd00a66d7d10dcbc3fd09a441d4d92c3cb72ade9a4e66b7a821a930f94321f25bb86e554d70a02af34ce1effffc1bf806f3360cb22772b2ebb42360f9fe93f5ce706f6f2578b967bc82f4954b804a93}
\pessHexLine{3369022f66252ca18db4ebaff87718b1f07cb22fc6eefef2c3a67a80284739170b95c2dd5fff819aeefefcb70f0d3fd4ac88da0f40ff8a12a6585465df7377899d10d5b20705e221fa51e6e5839e90d533e0e5fe78b430b77bb738ef4e0c96f031046b38822721fee8f4d8c864658941391c38922b9609e3ce03c457d9a6713e4a638f80ce56ace41e07f04bcc2a8ea143b52b90b5f81653f479d1b1cbe0459b}
\pessHexLine{a2c944d6354ae0bc3f822804a7b2f45e74097af2b31e09b5eeaa5871a850bb06f9ddf6daee56a7848314f434157a5ecbe7216b1ba994dd60f115086215c529368dc2678b7632c8355c13c8d34a31457a78dc8f33904710ec89cd0c46bdea327e4f2a6d16c6693b91de2def4e9f92c4e457768ba9b08b99afdb95ab896fc785981e30ef8850d3199fa89542e2d113f9b1cd447ac7260b2d610ca25e41c27b6bf1}
\pessHexLine{beb4738c14fa29f534a907716df7ed00fbeea927e7ea7768b42d09c115b661713aae930516650331cbcf3134bb25682af64183a2533c38b91609fe11f5457efd45fbdbca3bcde6954e2d90e64c2eb85b4cfd4ad605e212ff7b411450ab8ced40bad1a786929e030c7c4c260b868d96ae9146f3be8c6032c1aa10052ef21b0cf69c4f259fe77a418c736af9f0154b126cfae6aa33c1813a0c0f4a3e5d7e74c47b}
\pessHexLine{4abd9f9134f902cb6a8e40734939c59005496df67c6016ebba6656a9cb96aeaf45d37237ed8298d0e6da23118d0b780aa6fbee6bcc8565c54fc4bf47e25b2fc19a4acebd6480aa9e61cda70a6022a54bd93dea7d07a2d30cafb60f9efe7172ebc4d9ded1684bed69f31c0d5699588c3375962499cab0eab5ef8a0d5c1552f1e4b34c5fc330b9432ad8bef981e1aba0e1a3e7c9a39da367b9cd83724281582c24}
\pessHexLine{5be1508fddd185190de1b54489effe502450bee95406e7348f4b95cd33ec1e03c9933ac68712ca66a2c4129af079ebc0f6b88abfc87127c7bffcc5a7e8d6c13d46eb2c41fe34769ea30f5fc08951eae4ab2dbd1803c1a78f50efe7d4555da06198315477ca8f125ec532d3c85d516037fa5f204b8fe071081f37e799c744db20d0e40da3bc58340260df512c3ed1d43ed2738cfc09fe6c206d3613d955c60446}
\pessHexLine{b3a2abac34df8e4047fab259ed38d4ef9d0c572494c9f5eee9bcde011018fe9dc285e9911238c79226963c89a85da27c471d582faf1b6aea0da043be45f52d7411ade9b8c1ac130ce18b4da0aae5ce8430d47a9a6174b3f120ae6ff16e7d5a52789461ab61d9f29c8ac5b6795dbcb8d85065366d272249f30950531053d58ead68846ae1aace11cd29fea2ee4f9747531b758994d902df6a4dc7942d6b312ff2}
\pessHexLine{a431185fe86ae59c5d29f1763de33d3a286873fa36bc6ece344762873821317408dd70e85e683bd65c269abda4cabb2ed2a5e09ef71dbc6c196e1068ebcd7644befc400c4c88c585a894ac635548b7d5c21c8b10f8e7251b3c982e4d1f79890d96b9638fb008e16b62fb54dfa9fb5bf68e45335253994694e47da03dd13189eaaca81bd421b13ca3c6e65df22a61fd8e79d8048df9d86eb2e2f91c0d5bebbe2e}
\pessHexLine{e17196f0b0bd1d32a69d3484c3c337b18ba44fe8c835b66271cac482ef87d507546f60dbe156a3252b8dda3786ad3bae6c01e876bee3c60fce821e1a658306c260d130edb809722a4f43bc0bb112bae7dd3452884765525797cd8c3a536ad332748f2587b0dbffbb856d5b7709dedd0aef307b83233dbd70cbe6dd5e2bdaea90dbaebc3530dcee96ef8deb06192f0d8e9c28d1aa062de6d3e286cb94b3a4cfe6}
\pessHexLine{a6a978f29ebd49381c6b04f9eff9ed745dc8a58fd2a88b357d874c1d285d8f45153e68791bd7fae8c960465d9d472c3c881a2643c00ccbc22dc58a14fb7f23e95a5cbd58038fb6af071abaff69e0f12c6c6ff35af306cc09a3c75a01f507fe1eed8112983275bfb19a52c2696ff8ad582c0b5baa0683ef582f6e1ac436bcbd16b10bfa26dae8e3de1fec59bbb93c1398ce19c16aa7a578ba4cd5c4d9cb6e87b3}
\pessHexLine{7146b54edceb61c676db7a4bdfeb6d69812c5a4877c1dda6ca66b50febcb03729a4d7366578654b6640ca712dec5d1a03b8f745ef27130a56ba7d9eb7149892e59e1ff8df3476c62d165ffd5a1dfd058412f01f79f8577f35c431b7d6af04948f475d0cd56388a4f7ef1d49d967faa7e6bc6742f833ca4bd9b173799ee160ebf4477d7644ed33c20e2f697aec8beab5a1fefed462792fff7e0d3d1c70ba75e73}
\pessHexLine{9d2b8cadfb89ff02504b03041400000008000000210056f5cc18510400005c0c00002b000000757073747265616d2f504553532f487962726964436c6173736963616c457865637574696f6e2e6c65616ea556cd6ee44410bef75314e2b0b636eb151c170591c90681b2fc28c98a431479dbed9ad8c2763bddedfc1045e280105c9138a2bd708027e0cea3cc9350d56e7b3cc9cc264b9243daddd55f557d5f55}
\pessHexLine{756a9d77150ad17659552a28eb561b07dfee1d1e265f5c65a6cc0ff1acc3c695b25a67b35b496b4b25ab5dad4d5e36d2a115c14056157c255d519559329364951ca0acfaa5109f1de365ab2d9e4080b5a85ca91b219e3ffb407c08bbba6b1ce6a0060f40d6ae46693b83354504add10ae9ac3915e2a84002a80882aee8ce295d2394165aba4c3b4e8304a51b65d0e104d29069d96002f0a5b3429ad215353a0a}
\pessHexLine{c619a93c802aa43965cc061cfb90848b97a83a8e158ad23a6dae405a7f7ad6c9c675b59846e90ae9c0766d5b951c085985f0c8e91b838a68b36f20a36cf31ea42acf27210aab8c74aa003defa142c89f0071cd96c1275c68f3bd6d43d486a8909c7886736d68cb25e2d973211a0abf379a28bc37a4938c2b21748b0dbcc4c6e2ac0c8b9dea547b865ec90b582bbc38270a6556215cefc00c5ec0d1558b3770fc}
\pessHexLine{79d9385ac1cec9723d3b1122c7f9a022c51a21ddd81812ecc410cdc96207163fff06075d03b35800fd4481453a5bfcf47bfc4e90195c146890eecd2b7d012fb601135e25b56c5b8e614eb812b63f655f324ece65d521bbe9ac3c4528f8468449f88a1312ac796dd1c771bd54ed9bd67acb391b7b7c83b6ab1c5d89134575bc451239493ae60743f0db30e4712304e1926ef5929d94646f3b07c72f51953973bc}
\pessHexLine{77e6f99c7e13a79e90f727f22e89012959ea331f028c9310cc36106d5c0d38ecace78f9223b8d5225a1359106148b5670ed2756c70b5cfb8671e5f35fb43ca51e6577fd0aa60504cbe1bbd64bcc9388b5f7e945b2139161216bffe09fbf7f1b5048ab2a76cbd0dd915dda05e301a0a5ad19c69a8a4a2684d75411a279cf0101ebb4ce98eb980e3d76ceb4fd360bd055f4b9728695d2af39c2b8258ad6846e579}
\pessHexLine{5a21eff9fc0aa6c1d2a89634dbe87882d423b0fd0f68f409d53ecf589f9f2d489168735d4f43dca71c69564ae5d25ae7294704c4611aaf13b49f4aff5bccac7476ec9f61640eba06350fd945907362be41bb0012dfb916d5f2f2b6abb58aeac63ad3297a20e8ebdf7f56c81e3d6d41cffb8a78e4614a7dd02bf9a8c7f19402dbd0a08d48527aac1a3b187decb7fad3b9832489e371c794a785df9a2a8034e9df}
\pessHexLine{aba1025be7f4baf1b878456fe0addea627e3881fd0648f8dc87f47763ecf7bbb6ca2850f0c829f6ea589a26eda104fb377765437f6d1a4b71ed751bd04d38ea2bf06e71555f7d05d23c523b5d4068d7e408d5f67a0fac86e7a36d68fa38c8d321fbb8a6f192826846771e167715f1a7d9dd0bdbbf23fb0fd1e2bfdb44bfbee5c497063874605c3740f6ae1db65b3e14eff268d14ad7461a0230dbfe4fcb6a6de}
\pessHexLine{e0e17a4efdf2c793e1eb494fc3cd4369e0e6f17bacba47e25d43bb033c1f0ce0032f7720a7fe2775b278fbd7306ac662d91a07cbb065166fff168249bee79fc8ff00504b0304140000000800000021003083b8dd6c0b00007d32000022000000757073747265616d2f504553532f487962726964457865637574696f6e2e6c65616ebd5b498fdcc615bef7af78412edd568b5a8e32c6c88cacc087c0922d0901}
\pessHexLine{240cda45767148849bb8cca205f021089c6b8020a7c09700497e47fe897e49deab85552c16d9ec916ce830ecdadef75ebde5ab229597fb2ee3ab55d585591a419a5765ddc2b327cf9f075ff3a2e1a7d94559a76d923fb9e651d7a665b15afdee35bfaeca869f839ad5f048f6dcbbfb9bd56fe1f76991b61cb898c1f790a44d8b8bf006ae70251c5db19ae18082b5e925bf5773b6bf1765ac69d2886550f3a6ec}
\pessHexLine{ea8837abd58b84432c178b92328d38b0620fb85855a5c5052e94b3a24da306584de258d46637d026080dca187ee821ff10ac1e974554735ce84d8773ba1c32ce2e1151d3559598c4d31a70810e119c95750119bb6a8438d9555e15c0f3b4457d56515a475dda0ae010955dd1f2ba0980d096d91e7216d525b43543bc6983fab42c2dd00c0cd783aa2e115ac6f717bcfe72252d0017680da944c12f798d53a439}
\pessHexLine{e2544e33c6292b8ea64395485e9af35efc8aedf7d0157b9cddf0371d2f22b4d016ae9234e3909190abb2fe53533165c41e15ca2aeb7d031d1a2d67d769ce82d5dd7b2b849673395c38c33737619dee2d274024050817394bd543ef2b7f60574ecb0b5671a709a7bd201bad564d5b77687954ff65c32e1069c26bbe02a3f6d3aa8147f0f1cf7f874727701f7ba4dd9e5cf2a2757a5a1666fc7bdc18a71db71667}
\pessHexLine{9ca5ee786d87ef9519069d68cdf4923ced6b1ea57b5af9c91bdb3202ee6ab5e731fa46d5dee06ca901ce7ff74176a0fb142fd1b66b06a1eedff403fdaa9e000b062d77201c348c4c4033062d34c36e704c43e3addf34dafc74cc75427e81e3adb6d0fae133a29ee276846e8bb411b926ac3bdb3c6a173ad70e9dab666703c70474174e31121846eb7585b929a594d03b3b86455636b4a36212b42550c0ddc808}
\pessHexLine{690a563549d906800140b8e4bc01b2756d3bcac6da71b4c33be8648af31844cf23c46e37ba0aba4959f35c9862b748ee5aafa397de04c28e6434f14042e3cc597aca1dd7e80faa2bec1762f281bc43af18dea09e0d9609280bb4ec6b35692b563fc7be32e717cc11aa8343fcd58bdf1f01546ba9e188d0c267e0c95e04d7c3895843e953033398c4d0732340fcb64d600990d8741f3b4e0039cb734a0967988e}
\pessHexLine{f7c38d0b296046bbf7ac2e2be9349d1d581ffffa2f10133efef46f8fa35077ad23c7359bcc49c38df549479900eb8409ab5aa8eda13833a165c2e9018fe43a03bf99182c15fdf8f37f302bec30ec12163c80240c1e6cc1b43ca496871f7ffeafbb5f4a2fbf1de5b61d92fb2d6b83b7bc2e49d46e0b839f4222c7992a9b9b6ad4573b589fa2a81737155a5467ec382bafb07182240566ee29edb1cc116252f08d}
\pessHexLine{a04337f0f12f7fd3324d49b12aec25ab5391a5de9dc219bc52083ec06be4572d3ec1e9b9793eb39e5fa147b230acf92568596b926e61da906ff3c0c6832890239579d5c9dc483e5d762dfe84d756fd23a99ed5806afea9b5aa9c2a43e38f18f12a324633d7a1d8cc7f5a4181ceff63b2c5b181b45b02efbf5209488e14512297fe5654835b2c6e56df04233a319441b5e5132538b464b8be9d393c020ee40fd7}
\pessHexLine{589351a8aa2334e86c7713e518b4e1e8670d0a1395ab25125ba71769816c5332594131fb9af814eb6542c4d70335c64c56d623831890364a7743d5e42f602da8f363924a6a096f926c3ad9a809c3fa2254dd292e3db745eb843a7960fc31143924b0bd28ecd33e8613aa9fe0538267054828ab4fba0da930568f56425a1ed3b940c4ba68ff525549bd70440b2f71c849034a41e208b4cbcbfd0e2b568b805182}
\pessHexLine{68431164c2a2112648bcf6ab8577deca7c2640961bcf8a88cf6a3a7fa47d7ec3952a0e765773c94d39b565c2181fef5b0eafcbb1346d1f5daa5395611505420cefcd6ea5d53e78c28d6707a42a5203ad4ede6558fe76f4a78c7798fa0b7e810d712b4462a425f1c65712585be6b0ae74c6dfa870a5df985240f82c36ea8ad7f32bcb2e4e0d3d395c440321b592876a534f4f20ee0ad8c1c957b2c5ec0e8ddf4d}
\pessHexLine{55afa3c12ba6636190f236aaca2159ac96eba171697586a0a5eca331ae137c3e9dc5aa8be98931df807e4b6c7d7a3f8cc0923ec8fccaa33b79485994e7b5001a35a1c4c60d8ec1fe63c88af294b3aae2fe50240309d27536f4c7b3913faa70536bc5b6c3a934a26a69313a51a22191b1e36121cbca88d1ed579bd4657791e0a6e363da40c3331e5107efbdc23d6f8ec18feaff5c3849f83dea84daecfc373c36}
\pessHexLine{1a0790ed3bb1cc120cb8a67b0215733582918729018b59e548a4f48bb1d83e0cb97e9c123dc35e1c610e9b99ccd093a03cee9af0112275ba998623285c85643e2d3b034ea171a99e1e3703cb9db2363713d6ec891a82672955461ec86314dbefa98cc83f715f641e6a7983f39c0ca8a9fd1ffc3e3b3f1cc35a431da7961f6013e5aede1de265e979085079713c5240e5e803f8444ae6fa78e5c56b52b239ebb8}
\pessHexLine{9eab31cdf1ee81d863fdd6c099f0584a4de81a15f7731cae69ea54755892ad022d80ebeb4acb1e5d7fc760a531632135f588bc7218b236ce101655a1c3b946e399749383e2275d670cc7aaea3e2b4d829bf3a7c3f83eb5de73fb68b3c449c78a7b9cd5495951c20ada80b5d732e313e88eaeb2afe0b5396decfa9b3eca757436a04c776ed6decd1d5dd515f51d9838c44a6987b392597447a15aec8770b64024}
\pessHexLine{5ee19269da64653a78e9a3cb98cce7e935b7a8deab8df48657229738173c9f46e0a5a40a3d0719db5b626c28e9ad240c1b97aa40123ce83d3b7868e5425ae520af9f5343fa93466333f8302df6347b8c510ed9c89b8c85aa1a92efd7d851c961fd331a88d4b07e4b9d1bf8df3fd4a26ea6b01434096264d871ad91d0476780393cbe5420a8fc4f3fbedd2a78e3b81e401c8732f9169a2d11d45ec0f6398275f4}
\pessHexLine{5e82349c07e95c6bd800ad2e7dea38004dd1ba45b026afe85d84d377f103b4b3b7e15eeceaf051dfbcf495acf5d34a812549ef0a09f2835045bcd8ed2b1514d6ad36c07bb8bf95c7339952c565bd68df21db4406b94eb6f4be1f634b8487758ba3f375ceda28d109148776598bf0e9aa52d888d66aca9cfba4c85e4c7a9cfa2cf5b894e94b885465c4a96dc604ebc2770c3323a6184ebf76611f286d5cf6e140}
\pessHexLine{8e5dc86926e0992380966ce5bb677519b230cd70e7d2e8714955330b049a01732e96a63d17b262cf8547a9ee9097191d44ba739d6c423593e9069b9d780e831aea04099ac03295eab837c10dc1cdd3951635b419cb4001ea5c7a5fbe649f7069f1e585de22b1bed10aeb6027bee7814207da7ba0d7651446f205a881b7b5ee66e58bdb2d1c83610b06fdb990d474518492534a52c2c6b57cfd4a28e53b0a3c84}
\pessHexLine{aabc41a74b31e46a129397c11d89512593cfcbd40098f8f4c8e26a8aa8519fd439a9cde5ef38f9a9d4c7ccbe8cf762685d3b214aa69826c2909ed898bcd79e080ea7ba86fd3d7738f9e6c00911eb3ebbf05d65df2248769feecfbf9e579edf66e7956fcab721893cb24332682dfaad50db85c6f9423219f24779f70feb1e8a6ad86d2009d542d6171f631feb279251b7c2a1e5d3d0f7fb5fe880e76add224b0b}
\pessHexLine{561bb594732e504a1cbbb5f78e401e2379ecfade3b39c7ede7591b9fe56a43b79fa66b33ceeff1fda9d7be072240e6018b3a29f59d353e4708d8694f0a1c7ebbb253ff3e210f2ed46626118e49615c66285892c27886191f4306fb35e3d9cb7a3aaecd7361a4f0ae21bc5cd8e81b9b03a0750ed5806618e78cee9a8e19b52ca6f99dfce4f66591c6659d3f2f33a44242abe115adb94e5bc4375dc0fab656dad3}
\pessHexLine{a397c5f5a6353986e3c997b9f104f9b34d71c45d957fef77bffc6dd5e08e0abdeace1daa00bfe055959ffea0d6abb9b037fe7e3cfd71631ef76f7074ef7d65c07d669c85c171ac8719a71952215ffc587488d137989b5fdf6d96efc2b52e0ab7610ab22e585f29081de4770aeae592f946a14e2fb0f827e1c6b3a11e6712069f48757d9d9fd9e25bd779bdd1873ea01c6efa323290ac1697d1a3e3e9fa2852e0}
\pessHexLine{0f28baa9375f32d22fef7f22f83f504b030414000000080000002100b19843247f020000e706000023000000757073747265616d2f504553532f48796272696453657175656e7469616c2e6c65616ead554d8fd33010bde7570cb74474bd82235211adb688034248dd15876a15b9ceb4b148e2d476682b84c40121b8aec4911bbfacbf84b1e37e6c49b71cb6bdd89e37e379ef8d9c52654d81515437d3420a90}
\pessHexLine{65adb485f7a3f198bd594fb5cc462b148d95aa8aa257135cd5cae02d04b441d1462e2f9ec018170d5656f202709b03cb9cf020149d570df74719d65865066869738412b9693466a0d134856570711945152fd1d45c606727eca02745c5e00a2b834319168362aeb4b479f9962f8f4eae794d5c3f712df9b440f83c8021bc80eb758d5f60f25a56965630b8ddaf87b7d48caa842aebc6fa9c0c67309555063152}
\pessHexLine{eac9ce60904440bf7846a8016cbedf3d801d260f96a21efb54ac942b9209d9ac504b5610b778d6549043ffa5bb250e815646c89384d5da4bbd0b59ed14cd1377d0183e77eb248ac805a5b1f4ac52d558620a932b14327384470b2fc8e19e44f1d4ce09f0ffe4433de6859d252c74d1f73d391b717be439f3c0996f915482b06b2a63688269b48a354c5c6eaf552dd0ea419024ec1d0f5ed7042639535ca46a96}
\pessHexLine{d288d354538026402b98d34a2fdb6221d683838d2b812b2ea8b3fba3d64135341b328393614aba58b1009c9397665d9647562d95fe3854cda38f623c0541c8cdb7df212f77e5917dd8dd372550eeaa6d7e7ce5bdd0f33e2c3a1cdd47a9fc530f098eb53ae7d258a5dd5ee4bca2d18ce3fd94b631f62c6124407563b0adde31f53b647294fb9c4e9c6081186c7efe8134787bacc68dcbf4e834dcd78377dc32c1}
\pessHexLine{8d4d7996ed3da74d5aa03bf32aedaff7faa407b71f79d73e6e8fed9bb4869e51a1343daf8ee7affb068edda5c1c10368979927a1ff187b0279d2de56b86ec983da419d34fccf2aebdeb833df89bf504b030414000000080000002100e780180a210700003e1c00001f000000757073747265616d2f504553532f496465616c53616d706c65722e6c65616eed59dd8edb4414bef7531cc44d829c6ccb65c522a0}
\pessHexLine{da952a41a9b4bda8ba0aeec49e24a3da33cecc38bb6985845454953b40e212f50609789abe439e8433331effc5d964b7402b446fe2b5cf9c39bfdff969269222a5419017d394c5c0b25c480d0f4ececec627973155ea81143386143b094e4521199541f0d939bdcc85a2132869158d35133c088e461f041fc25d9199cf09d04b126b209ca46bc5148819e80505965092e237c313527211040f17f8d55c0eb1e0}
\pessHexLine{1c99294b88870ba49c31ce34c59f29959609818ce4f0e4cd0bb8038f60f3f26778fc954860f924d0c21e94e68258145c333e37f7e1836654a12889258851c2945e42a95283641cdcd3904bb1426a2e644652f68c18e5ec598227d39429fc7b941123beb8c0e353bc2a81999096b9d53a50cb82489a8c6a3d43603c4e8bc4c864e87267709436c6eb9016a6eb5a228eafcc3de320b82f0099715d64103319174c}
\pessHexLine{874067331633941a94269a8e724973229da4c838a6492169888f34b6e23a19c3006524e95c48a617197a4eb38c1ea99cc414e6282f5e42d1416828a5a8d428d202051b07a3a320e024a38ed2c6c43de3c53362ec88212172ca41c5f893c0176cfe754e5116215510ac8864648a6a3e5fa2bb36dffff22d9cdfa78fa944a526f0fc11be7cb8cee947f8fa94718d8ff068622269040feb18c84cf412e98380c4d6}
\pessHexLine{bbd6e4140db5467be58576a64fd720784cc78052a39d85a419e422c7f3c63a5156a49ae518b64caf61b0154443b81300fe6b25c5b83e0f8356368c5becdebc18c231947a8c632213e47de7181d8b3c1764456161fe6c7328e32052e8df372f905061eea10aa8c7792fe50488860512167c26d264a7a848610d12a1f5a2982873c81af64c4b868999b339157c2152eab311d96144e3af14998bd18a5908171833}
\pessHexLine{028d4c4015396a8cae9e1778aa6568c728c2fc8fc42c6adcd063696be7c162696260099f74ece61d710bbfb4352c85dde7885d76df36544492243252ee658aece4059cef08a7d06a66e5af7c24323a27982019d3cdc067bc0a710f461e0f164455815ca15909279030159b54e7f11a0a83b18c5748d7728401afb365449b2af786fb40e2ab76ecdf75128d1d8fae4dda2c91a3c4a0b7e7d09b57db0fa4c5805f}
\pessHexLine{873082db43f8063eaebc6483fefc8a9bc2feb4093bd2460463133d918b8b485f88124ace4af3191a5f874a68f1e62fa3aa646b6dc91147f06ba12d802574e6bf9e702ae73bd0c3e8875aa14a9b573f416ddcf0fa660d6afc6ade1bd165e47d1ed12b44b14e698b8c64dd3cf01c0e4ca7063ab55887bd6cc3de409cecd20c71e30aa438c5f7378583269c6c99c4eb66737b8fa9271e567bf5b51a44b038ad4b98}
\pessHexLine{23eef403922a9614d4f4053b42cdb6495f928b0392b60eb9eb67eed196356adf7811226edab2f9a1f0710b363ffc56cbefd2beb4b0cd4e44b155c5b393bee5eb68589919cb82a27a8ce5b13a332b381a3982e34f61e7f16d2d0c07c1e93f1c60ddac6fdbe1186ef76592279a9441b879f963536fb4571d76c6788aa63318706a8aec5cc3603b8bf0b6c5e970e8c2f0730d29b50d00c173fdf8d70950dbde9aa6}
\pessHexLine{9dbb9ed7b6ad65d4b64b7ed51247b6ff8c888eec6591bd6c6fdd37b1d2a9fc7fa33706b77dc539c2628377f942b5e5a699fb0efb0a18aacd4b2637c9379a2a0ab7509c5d825c9b65b7d3c1e604d9b54c3af0095a1be0c6fdadbfccc52ff1a5e0808ea8502686d0ef41fb6c5f85e8af26250fe7d936411d85980b533265295edf8e456ff13d0a5a0362eed408ee0741d36ed9e1b581de306766566c4c86b65186}
\pessHexLine{8614a61574e967d0c748d2ca9f0a9f7a55785f13e8adf2a7038a2e277a1af6aba1c5401cda006b6d3b9e3cf3103a0d4a1b5151664dddc333ecca2dc8fa1875bedf1ac6cb01c98dea1e30cd0ccc7491d0cec2c0f4f10667150ece8de8b083783b002c7b1acddc758d38708b851b8f4e29d5b0da1e38cbfb1ea485ea4f89521043b00f7f86c37701b3ab1b21e9aa059649557ecb9adb6ba4a8dccea8129eea327c}
\pessHexLine{486c8ecdccb573247634c36ea7e8a32e16f592a7ecd1b11e2fedcea6b520f383a3236a85960f295bcd77cf08d6744f6bd3058754b7eb44093c1d3686c4a50f968f76b7e2cd16bbe7c62827e89d156a1f952d8e6d64fad68e664944fc16d16c0e1d3e0bc53442b79ffbcc7a6f69903a1308d44cabc6ee636c569466105718a67efba16a58082b9fb51020c46be794178cd3f2faa009ec762568ae3597d5f8605c}
\pessHexLine{358693caf566fcf790623b37e6b6a6c4141dbf17ac767a767907ca2d0329947160a630b3b8c9f19961d62c5892200a57cbbd56298a94dbea45de82266c7dd178b7c5681f8ebd1d925501baa7e5dabcfafd7dcb9a8648df810cfb46b0615bee9d23cad0ce2815edbf5ffe5dfa6e5eff711020238bb00d73f8c20ad99d5e0de1d62c68c7a40e7d7f1f56751b9bd77fee5aa3ba2db4d9d12d889c9728ed9166546d}
\pessHexLine{985c1292428b0cf33a2669badeee08b7d2b07ffcded703fc9f32ffe99409603f685fab17a15890b6ff83e72f504b0304140000000800000021002e67a5a1440600005c19000023000000757073747265616d2f504553532f496e7465676572416c676f726974686d2e6c65616ed5594b8f134710becfafa81b9e64779635b78545611f28880450cc098446ed99b6a7c5b87bb6bb67d77614298708855b1429e2}
\pessHexLine{149103521229f7dce19ff897a4aa7b6ccfdae34750c2022bb1f3a8aaaeaec7575fcf0e545ae63c088ab29b8b04c4a050dac2a3d34e27ba272def737dac34ef241977720d625f9305a61f69fc9dd88ecacfb90e822f9ef261a10c7f06958ae189154a06812ab80493e0af148e44ff61c135b34a9b20906cc04dc1127e69fd3b795f6961b341a5eade1d33ad47e499bfed58d615b9b0a3bbaad482eb85a7e85b4f}
\pessHexLine{e48bb20f75cab590fd9ad9d9bb6f386d06fd350b2f4e047a68936ce1f1916632c98ecab4cf6dcdde0997861f89fadd6c3b5fb10bff78f6e45861588df0613a675ab02e3afded000e60f2c32fdf058190c6e23a1c9e732d797e4f16a53de1894849f0f40c5a298adec5e5063079f1332985d032f8ccad73df291de39eacf69b8b3a192b380c42380800ff5db2b54ac7ad0a2918d43a84ee08351366b80103b76e}
\pessHexLine{de06217b5cc7534f8320e5bdca5d5728a5212f59839f19393ff9f1fb6c07da3079f90697c842e7562b63b357d7e1166a67245f70437bebaa61a76012c8eae7b08feff1c92355605192bf90863e7ee82d5a6b795f9c34ae88969d9d303a677934f01e46563d6036086cc6b1c20697dd8f314557b1056786542f0773611fb39464ec9c4346b72b775c682c546d47d13eca97b2a7f2f4b2717cac06bccf564502d3}
\pessHexLine{6eaf2c14ad0d71403fde8470b855c27d6920def8ccc7aa174b2525ef6f13bc88e0b33940f9d585677d746e391920b7eca8e051c274baa9e35b8af092a727642d5c1f5743b8122e14a3af46e1513df6ea71a2b4c6c9b06ca6edca525fc0d3c98b9f9a0a6f41e319308b6ba00e1fb2c4c6985a2f87cf6a2074c24da245e1827505b9a13af3030ccba51a99a7325129cea1a8c1c3859857b777dcad77a9574aecf3}
\pessHexLine{c3db90f3d8e2144270ea8e202524e77e335e0b17f0210bc3b0de408d09dc5cf73ea6983a85e3ded7cc878fa737321cad9970ef59bbf0ee55d522ff7d53f8512bfac21ea9218abe7b55bf732592730b05137a2d7e93cd2a01304420a2ffda34e24a992a476e6021f9a1331aedefc026917618047bbbbbf038e380dd5462499801cbf3ddca99aee33b38eccfd5731cfd087f90207b41bf914e784208c651416032}
\pessHexLine{0d2a37bd20929dbe9068f1828b7e6679ba9bd2f6e14258891b8b60772f40f8257ba5751468debe449aaea8cc3a9e4690265deebb353a442e9c530fab8e5d95d8309ca5f61eea3ce04fb8561ba69843d0c9eb3f5acb0c64a91a24bf3679fd272e509426abb0bc899a473e2dcee733b2bfde833a54d49169c9d30e64188cd6654458b2b63028d18bd894853b4c7c6469f5b0b2329b95075d46eebdfdabe51a70f2}
\pessHexLine{f237d784e8d4ef2bcf50d1b4feeff391f3cea91ed6e1664bad76b8408628a98ba3dee525f2ad8687012474a84ac4e8fa6c3c13dafc9f15c98a221fb9ba9c253b86783ebec634bec655fcc63e7cf5703496718532148eadebd8adb80ad09f93a575f3762b741f2fe6f2d372be1dae4fcbf6f5397e9fa29e3bb0057ed58b0962d27bfb374e248b453c866cecec78e649804393f4091a8c50e2187961cccfe2e9a5}
\pessHexLine{e8f5ae392b1b8a3f8c06055a7653d673d3655eea7928aee8641c17fd37a4177f5ce828de195d54a6706bde16414e338c2609f5fbc7361dfdebb67bfd6b087b70c3bd9ab9bb01b93e1848cdb389beec4cd1ca39f96c7aa880edaad2ef2c6ea8283a112ecfc429d1e2439e94c887a02a1760d32f4307c8aea6dd7e4e0cca13b61d381746104322b2c4b4304aee0448b82a4226135d236453eea6909a89be44de95}
\pessHexLine{d00734336dc666de55a30b9f34ef12bd59b068c5cfb0bcc8d09778b5b02e054fc2fabaa48ac80d5f8d6cf3b035aabb9c1f4f1933a2ad8371e4c41534101106d573799cf26f97fe52e32565f8ac64d29683dd9c5d04c9fcc36104a7b8ee085469e97c220c0acf1977a2f21c83a0e4cd59039284c5eea2a3727bef46143ccef091b1ccf2019758ae0af9bd5416bb1084353cef0133068f80b8ad3e0aed7ade3f14}
\pessHexLine{768481c47385aba3293ecddb628a791f273ea1f9e168e7ea881c45a2526cad2f9d662e17ce38d31aa8dd607806b5d5b7c099383e32452e684e1a3aa5653884dcf9af3e97106f97397dd33a3b0d43ab49cec372ddfee6665bbff0a6cc2c63789319f77dc57d170dc9c580633336ffbde21f504b030414000000080000002100200eb5280a060000ea14000026000000757073747265616d2f504553532f496e74}
\pessHexLine{65676572436f72655363686564756c652e6c65616eed58cf6f1b4514beef5ff18ebbe06c1b736b9b8a266904a2d008172e51648d77c7de51f7976676533b05894385ca158138a172a80448dcb997ffc47f09df9b596f365b3b4e01410fc48aed7d33f3de9bf77defbd1967455ca7d2f3ca7a92aa88545616baa2e3fba351785068792f9d155a5549f6403cf1bcf74fe4bc2c8c3ca566ba9151a58adcf38a52e6}
\pessHexLine{64227cc4b4af660f4ba9455568e379b9c8a42945249dd20ff34acea466dda32891ceb85ded6c0aad173ce81e479598a854558ba3a2d64aea9ef458175395f6e73ed4b1d42a9f75d4b6639fc2a275d9f4060e159caca2a427ded7228f92fd3a9ec9aaa3ef50e646eeabee5337524edc4a0e0a44d52817a933a19598c0e9a719dda2e5b3efbff4bc1b3b3bf4289114893c56b1a82455626648200c32af338e25e2}
\pessHexLine{1a2b8d70a70b9aea22a32a914a931d05105151e858e5986742dab9e1c572ca3a1e2853d1d318868ee06c46cbafbfb526c92f216b513e12994a179fe56a5ae82c3c4e454e71800976b9bf61da2331a312b3f63ca2cc86aea427d82e1ebfa0705aa729eddda5133f3875125322a0a468023124fcd7577d005c2aed0062fda1025b742e52bae59c098be9514edb56454ca2200435b0ba310563d33ae798b057b18c}
\pessHexLine{542cafb68fa99f8b5421eed6693c0681e721ec989ead823bcef0fd2f06d87ae6b3471b67ae626cfd5e3e7fde625ac2d277ad74c36a4b22f8b14793058c45c248d3056985911bc0ecdb645000e8a4b132b84ab143750da8ad36ba73fbee1b281cd01634cca0c5f23ab89dbe0e562af35995fc8d84f0dbf80761a36cf9cd4be8799776b7c7f9522c36c64fce4584acb3747736c68ec9709fc6340ec20a45c9903f}
\pessHexLine{59588d2025673b4acd0c0520fd482ec88f49f4b718903f87ec10b3aafd62eef6b37cf692dd7e22d52c418919d5994b9384ddf5053eed9c20a07978265254f3228f50cdeaca9630b69baa29561eb4956b83ed8463be7cfe5532a0a18d594c4993018968876ed21dac4e787e298d817c52cc4725871f720ef21d961c17659d0a46bb4da3912ba6bc92bfee5a1ba3ebe6983fb52207347b00eff0ce3e04bcf195a7}
\pessHexLine{552715af4abaadfae896d5c8bdc27f58da9df817d0d01f3f74816a8a6c599ba453b2ba0d276c3b8777b9aea24372c3bb0fd4d01e66a1f3eb509a48abc66cc1ed52c687ec68d03edeb38f5ea7745a4ea4727cc13e57451db86e1d4cb8fd06707a5b106c49b516468028d1d224450a4d67ca28cb2eeb4f1fee809215acecd57c61a9ea4c3d0017fba62c5e006ebe08770774ad79c36ea1eff17b6cead21e91fee7}
\pessHexLine{f97578eef401a46ee5e9d1bbb139111cba57bff98c14b6f59385022efc7ca9b6b1193b636f9d7818ac52cbef17a63ede2310a9013d085d0524df1499849e00da6fb6055d94254e5d9c7e2dfaa8c3171c3c670a9e374e9f373e6f08db632ecfd74ab9edc9636deefd4b9686c1960df7d1385f8bd185a22d85ac1b6adbf6b0ead5ef8413a12ee04072ee759aa572b78ab1dbca382a341f955fdfce10afdd55a6b3}
\pessHexLine{83ec7cc25ff03674169c4aa6e3ba76678af44c6a5bb7dfaa02c0a7f5376926a6b97c91df9e69b6267328aa4a44499889d2eb9fa8af9b6d9651ad4d7b7cb6671a9c8c78b4d4b864e96a11744b701bf3b7b4f8fe4705ee828aeb827dad9ab6624127d9fea1046f5335857f497a91b1c5a412806df9e217e03d401ef2bb9ea6cb17bfb273f6d80b568c413226459276f27c532fbe926ce395ed5e6eaf2edd90d498}
\pessHexLine{3655b9026f23feeda14d8e44184870b9107945a68e22d60e42547c59b78541c65e2af44cee888c8ff2356e9513fb9b41489f14a818b9913b56a7ca633947b4e083d5224da532ce146588f7912a19dbabfb3ad63bc36f1beb13b753c83ea077fa8ba1ae7390c3f8a825eed02afc31a01bf49e55d66e700ba55bf626e20ce06829e205cb38c066ec1ed772a1f1d45b433ffc1fe1fff063bc99c7aa6c78e894db86}
\pessHexLine{31b49dc199644ff91eb8790b6f72ec68f743a49fd0496fe96075e4b09a4fed3497b6db5ba75d322ea6b833ce6c0ef08b0371b12df4bc23b765abd9656b826ce836d64b61683a270682362cce211b17772f5d575b9c37c8ea89fd3dc68df7329d07b444164a066785cfba46a1113aa034a0e602bc2a1f9e27f378f3af8c7f02504b0304140000000800000021005216acaad10500003e1100002f000000757073}
\pessHexLine{747265616d2f504553532f4b65726e656c436f6d70616374457865637574696f6e426f756e64732e6c65616ebd58cd6edb4610bef329a6a75052a25856dc1a4653b47212d4a89d3a568000096262458ecc75482eb35c5a528a023d14457b2dd0732e05da3e41ef7d143f49677649eacf72ec14a81d98e472e79b9ffde68749555426e87979394a640832cd953670fc7838ec3e15465ee0be4a73119a7d5598ab}
\pessHexLine{3655af1f4f312c8d54d9409559546c861b8a344f505b38efcb5738cd5581afa1da5f60c8209e77ffde27f03c4620e85224103a2d80b59a3b054c947e03228b20215830629460013203a5e599cc484866796960244dd1857bf73d2f1329160483ce9e6f5067986cb0df533966508474896020cfbecd510ba374e15eec0bad67fb4a2354f203351de6893430244324ddcc8eb51acb04e70b4f54a9256a3812323b}
\pessHexLine{c1829e42acb459cca7658a5a865580ea1d05ac1d036cb2b94013a89c572015d3af51683342610ae8ed6cf1cfca86130c1f616e62e8f33bcfc4480ea57406428771c0710bd438c8555e26c2ca7c97c21e5cfef8dbf7e04774f784829dc2e54fbff25a0bfc98172f7ffee1fc2ef4e0f297df2182f39607f4e3cb7a3b6f834307c3f739dd8ed4f478ae24b2a2db700a872dd8b3e21573ac5d27384e1c49ba6c21f8}
\pessHexLine{27f22c362425216e59d143e8409fecf8c3ca421d2d27dec4ac6b64f806cd6033c6a7b0f7104633428905112cd67693f5c3cc72ec8642475788b2e5fe61a7d76ac401f4045e39ba3d52291d7f37228a32670206796df738252396aa2c7ea17474ac3192a130d8f0a16bed583896804866f5431c35da7235098a320c1db64af14c348e50c6911b5bf0f975aedcce789c7276121c31ac9b6b1505acc41f97199c43}
\pessHexLine{000fbf80c43099aabf08fe6806118632c256754cfe82d72f6464e2c6d142f2f19361b173f3bcd56a7c916ca8cc229cf249327240bfd6457760cd4ec33b734d3a0b0e9a65f6047530e2e47152b540a8b2c2e832a47ca7a77ffe86321bab24ba8e874b619e4b7c987bcf4a9199325d4efe6e63270803ed05702fd7f282e80075b67215244f9259a6524945cf1f00d53c88e4780c07559eb91c8c07f438b01ced6f}
\pessHexLine{b5fd834e6fabc529c89c367699967abc32e2a4ac56766b698bb8e780f915d594b63f229e77fa5b75a26eb74d67bb3deaec6cb7071dde49770fb67777db83d33ea97bd076ea7b5ba7bd6db680244ffb2b6996f33345bacb144e307097b101b2bfbfc0e10919e39c2008465dc4bb4a9e296783d85ac049a828ed014b5e89e1e417441bc1419fa359a9defe8c2ae8ba43c424918415bf03a7601e7ab731ce9bf70f}
\pessHexLine{e738bd390e68999d2d6104b5756999b087ee421e5ae24fbc8d5c71152488882919ad5382d60ca9ce6fe56058d95ad7eedab67a3c67dcc1fa01c21244f5d0dbb9e2645c515d389ae5c2b09c789b8d98fb7c21b4e45160deac3c4f18a3e5a8a448bc4a54c89381a6b25a8692f6bd8683cce019eaaf92339a1c4c9c76dfb8628745a8a56b961bb61cf1ec5472ee6fa80cbab97d7c81195589a6c93a8080b3774816}
\pessHexLine{217754714d4f9577a9b1b89e2aeb8c14cd2baee5825e7043c5a2703d75980beea6a2d3a3b72b3db68218ce1b31dfbaae3dacf18747b4365c13f66f103076864c2713ad41adae16919c56c013e4432f2a6f3f0a2e922966b63e52a8aae47849c7b111ad3aaa35a49af9091a78c4fcbcbd35b53ce7d2537c895addda0a525c3971f9fecf0f08dbceba16900cef5cbeffab71256457c258d16c0d8f5cf0e9dab4d2}
\pessHexLine{21c4fcef68c97495619a9b593d07d46261d7b657ba266a3294efd0ce0664e73bf27479eb828635a9daba05c6bfbd26de1b23b5d1ac7a8c20af0bcc9edb1a506fae19774508ecd056c9c20daa9d6f176ceb26dbe6735254d0b70ea82ce187ffc62696fe88d878ab2c7c5b1dd47f23d4ede8f47f92a96ac48c50955377f6cf4ad433deb6ea5563684d8806a46090cd1f3e37b1892ab89d8b2d333a3b55adab0c5b}
\pessHexLine{98d6edd4b916efc612db4d1b246e934b845b1c676ffe65734df8b9e22f69a019b01a3c96bf1a7828bcc187d8ad54edae68729f11feea4c1b34bf74daa4836cf16fd871ebf1bed5ea1a2d3257acfdf5416839ab5b9e8724f5e1ff26f817504b0304140000000800000021002ef3e4183a0c00002a2f000025000000757073747265616d2f504553532f4b65726e656c436f6e737472756374696f6e2e6c65616e}
\pessHexLine{cd1adb6ee3c6f55d5f31455140da95e5cb4310f89276bbeb05822e36065cd4401606439123716c8a64c9912ded36401f82207d2b0a147d4c1f02b405fadef7f44ffc253de7cc85332445c99b6d9b35e2c83373eed739a3451e2f533e1814cb692a222616455e4a76717e7939f9152f339ebec817a1c806835fbce1ab22aff835d3472b1e4991c3cefede4f063f65bf4e380b23b90c53562dc234650bc41c967b}
\pessHexLine{b78486457956c97219c9bc1c0c9e31bd5ac19fbc6242560cd0035a215951026424f762a2cc625e45a52890d698894cf2392f15f265351e84590c903c5aca709a72a092a6a282a37b258ff23b5eaed96c9911a3136231e2a5143311859233d8868f405e267c508839cfb3240724c0c042547c8cebacc80b100311b069becce2312392845ad3e031bb1732e3553519eced0f0659b8e0551146dcd5e373233fe92c}
\pessHexLine{2f78a6769f8765b97e0e5a700f5fd2c9a5bfa82ce1aebc123329b2b983ed12d4205221d72ff365294051feea4599cf049a5b64a86271c7d96512169c0d17ec983d7cf5e711bb4f40a00163bf03c5a5297d48f37b361470e025905f8cd850eac38341389d96fc8e7d9a154bc9de69245fb2616c4eb387afffa4100f2b5853d400c7f119a05e84324a5885da4b88d20469b2b34fd80b3117f297f98ac56a1d5910}
\pessHexLine{4ce2d6abfc9e762b16e312ca52c930036d0be402a8ca35d0781433cc400d952431ab9045365d03f928acc0472a767af2099098f1323014078398cfc0e7f232ae1c82ef5a0461cd21082cade02f97947f7c9b765693bb30ad1513c08f5d25961ca77d9c1e76203ecd571735fab67d8a143d1f6df304ad033104cebd70580af86f83282ce3c7b10674982b17e88d9d19bb4d085f9ff1ac1c460cbe826cc586adf8}
\pessHexLine{9ac4daf5148ff16852ad170b1b075a480d9d1a5fd487715b03901d6ef9da9732dc2667db331ebefa4e99e49e8b7922797cb95cb0216435962027c310fe4fa74600ad7d7105a159d91cf22294e156364cdc57c489e5085d41e55a4504fed659cfe593ce22aaf64a1dc9ecdf7f71e39a14f49b3015f17615ddc21a4901dba813c8638552ca013b65b713c3e2c3377f73fe3a6543cf616e274638d4161e26a7ea3d}
\pessHexLine{74ca0e3f02477e86942dc4c337bf672bb67634a0a1c6b0fcf087bfc216f04e4719f900021bc42bf63387c7b3d6fedadbaff10c6f2746f3407b3439244acdd523cb24fedbc5659a68318bb0338be2bd901ca954a4abc3735573f9764343d4be736dcdf6f7b58b9086be544e8321bc934f3b881aee7da6f299ebdd676c08a9edb20833a69091fd9fb243c7e5c9e87070350629ebdc66180aee767167e5744901fd}
\pessHexLine{02ecb9348118385c23c19af395788b5e396c6c77392a4a5eab6d68f5a5b674668c2b68f6589ea56bf6860e8fad1c6327d18ed141c7bac85d932e662283d8fef6efd3359cab04b411d05a8cd9cf8331232ef1e3c3b7ff80b3dfff4b65ca00b40c29b2928cc4563b90bacb9c549a00be048e90a4357e58ae5131964f25f63fb8b13a0052ab2bd84171906d70ce80fab38a645e3521d608b1ee81581384caeb591e}
\pessHexLine{dc976111d86e12881d00f801687fcdf2059f831e9d8fc43bb966965f01e04eced9dd51295b935521c924638661fe1d7098c0a944e286d42b628b83eb72e5fb3814850c9bdfd83a1d56b46e2f1759942e630e0d97aa6c0cf8421656d887776fb95151eb62b7b8f8101a31b1023d08e6915a5a5a30e29eb28366540dbdb6c534c3ddb145a04e7c39463714943a7a83ad86ea0db72484263db93a005e0e48cc6e0b}
\pessHexLine{1a428c2db3599ec68d630546d5cafdb85ce88eca047033b4c9b73745758b08e93704c149f52afa10416fa8bb7742fcdba40b66ab0c1e77fc103aef1baeee2d9edb2523031f256136e7bbd4ac952a74bb1c5deb7ebb370b41b835520a32b86a83f9a9a81b6cadc17e683e52c67e6c3e6ac7dc911b7321f9e229b26ac3083debd8753325c9291213268e9ea05a8555eb0ed9ebd0cf5e00ddce5329dc822f88f045}
\pessHexLine{28ca4d36443640a295562d6aab599a50895de638847e1adaad0d7bd83359942a5a297b6ec47474c29c6ce0c5e998bd0ee5a45a4e838aa733f517f216bce5653e66f83b582cd3310be398d6ae29e64eb49fa432c86741cae937ac33b2cb6877eed6ff0feeea2ba275d6c7178cff8dcb6a5070195851876ddd1839d5a42e26bb5510274c151398d742ad209bdbbdf4ac13ddf0a0260180276da756295cfd67f3b7}
\pessHexLine{810e5d16fd2278e8174162193d23d4ae81d6076b0779c6afd9b212d91caeb2098e8a7ca42d5d74441e7c1a29c65c0ab556fc0ad9419934bfa9d6acdcdececf1690524b4827926628ed1f07831af5e0b06ed76c7ab35337e3b9a94018f4aa9b8dbd4d9044da9721083996ce2b2a607d79ef86490badddbebb8b3805769e3c12f17b34a18f22d09df0d5c8665bc2bfd12d02e8951a5748fe36db585bee9e6cfe3b}
\pessHexLine{16fd4106fdf0f6f472dca3405b29a4d1477fc89ebb8e44256bc3d2a0d38dc93389c614d4adbe7643e6788f8eef3dbabd3a3bd5aedd9b9d88c7c874824ab5cd12bbba326a686daded964970fb7b7bec3340baccc42c2f17e3fa4566d3530e76a27054bf86e8b719f725659aaf26ec9c76a765984509a46b5ea9f47e079d2c3ed998271d9adeb3b01432597029a29301be22e19cdfbec72873e1fb8b7dddc9a7a9}
\pessHexLine{98535da800169c495450dbca39071f805c34617bfb7a48af79de713a63e259d4f12c4c23a1d71bfdc4cef31c38544fc48805eda2aa3d8b0f6b12e6aa2bd4d022830f107b604409daaca8a78b7924623e2296891785e5192051d0cf3c1acc6902fdb7a1cfca9897504b2731bf136a508ffe11ccc3823000630e7cc6e77a18d53131637b3d63aa03c58bbd1e4268deb337e1b442cf44b4885b758eea92a85a1525}
\pessHexLine{cc36969111eff29972c9cea9e35599642273681fac9acea9ff0041ce0d83672d85a9bbfb9bf36ba78bf834930a13319d67c8777d01abd1c3f5da1ae2bc21f8741da8d789443d981e373d0594f531a4c073d5d7d409cc9de78d9bc3473215f9623d3953ccbced9d1e22a55a0b8ad3669b467c5a9329e5294bbd6ddef895640bf3ee82cf27782300f7b59365c5d52c4c2bac06dfff737be868b6943df4e9b17fe8}
\pessHexLine{daa257867a89e8273c1570b9d7b4483b23cd54b58c2296b5d97a0d2c91f2c974dd7cd41e8cffd0d3549c8ab292cfcbbca2ce346643c20379f67583c694cff0ddf7d87932d3166fa109f459179bef702ee2928751e209e056dab883cd804078d5c7ee856e539c86fe4cfd11e82912ae62fe129d827ebee166f4b17d5fa963ce85ee01dbe6b08ab083b1bc0f7dc7edd2dce75a75fad107d4d7a6ffc4bb256e64dc}
\pessHexLine{677267542d4188af9de4a8b38a4ad1dcb648907aed298850c563e7555633a1877c88014900be9386cfdbf164d745ba5bda3d08eca71beced16a7215684944f20d4f5f598668caa753205092ade6872e461d04c3b20be7edc3ce5538522425da9cf2cd9a74b0c6f94d55568db32d1545764d0a6077591ad05121e587f55f4914750a30deb7bcd9b3b94b4864cdabe040b1fb173685b56277940dd41d6bda673bc}
\pessHexLine{9f037741b59cdafb784bbbea9e728607434c15816a0883bae1eb7016976f47df1e2bc3a6e38d4cadf78fb5a34a8d2b0e1b09d226d5adf0d47161ab65d2c670c36843f95672e52054d5098a79d7e807db4cc48c3a1b7b5cb446649d302aacebf260fa001df958a9e8c520d2d95f7f9fc664feda0eae0a9c3b8d3c1ae32d0b7ebd4a73fc9d087dbff1319a7b4e076232ed088b8a2983ad1ca71b3fd57e4bf24179}
\pessHexLine{d4deb7d76975226e9fe82e830a2308d006f08f999afcd45927d044b4bc5c1eda764f767609361c1e7b07ee492c2d7e09ea7c037daf1ddc85fcb622dbc819615767d8ac4dcbdec73907c43e0981df75beb31d2a4f6c3d36364e204952ba1b0b4e1de41def6b1e5bfdca149be5419c51be2820eafcade3330f116b9c0ae678cdd3286b71a412a7a3f7732f673465432cd4e05d72899714be28e4ba2e9d6cd8cdf1}
\pessHexLine{48df1f1294cbc38e89e3c6f68e9716bfea73c35e9419ef60b48ac294b7bbad5eaf6cc7417fbfb51d59cba3fda4d0df6f3552a3b8817ce80c98201bebd4a846693c0ecc4ccd9d0225b1675dac294a37e0594dd5d978d87106366eba5963f0d90bac4a898d1c1a12d1f7688dafba8fb8709b2a8a14bf511b9a9911ebf85eedc0f9c2d517a7871f3dfb420d75ccb40b87609533582ab95c9619903238ed3b288d77}
\pessHexLine{ec40d73062c7663f82514f6b6e69e750daec89beae8fe8399a7242df21d061c14be9ceb1add8ce572c5553f963917fd8fd35cd2dca50df87eb2f86d8a23e7cfdc78e6f975edb99eab0ed182d7247f07338187050daa6ef6cff07504b030414000000080000002100df1c3acd3f090000791b000027000000757073747265616d2f504553532f4b65726e656c44656e73655265736f75726365732e6c65616ecd}
\pessHexLine{595b6fdcc6157ee7af38451e4c3af25a721db756e3a295d7a98d5ab6eb7561a182c2cc92b3cb6978d9e590ba2408100445d1be1628fa54e4250fed2fe87bfb4ff44bfa9d99e165b994e4b82dd005b45ccee59cef5ce79c5156c4752a3d6f55cf531591ca564559d1ab27b3d9e4f14584a1d752177519c9b72aae12ed793f3b96e7ab42cb13725bb48c2a55e49e77f7ce0fbc0fe84d224944552d528a65ae25c9}
\pessHexLine{7319d5bc8254ae552ca9c20a9d8934bdf3b92c7399d2bc147994781e6fcd188f284917e9a92ca92a95d4342faa047422a9359572a932a927f4b800f5752df32abd2055698a0c5ecbd5d39558825aad2b9a4b8a8a3aaf644cf254e67496e08b417c02c11498d8b54a83c50ac2605d5590aea348ca786250cdb13fa64496589647691d031468951794285d1578160b90149593d950dc716b55be64765eaa2a5942}
\pessHexLine{2d0ee74ac43cb5435a81141e225ba5666021540a1073e88b04f84a514244f059690ba72f0e0417a555ea5951c6776319153184ca4454169a717d36654c6f9322958f0b5d7d36f1eedcf5bc5c408b2b11496bec5f1a5398958dc5616c2dabb05819e365e2fc2980547329c072efc12e7f3c4f5430d1bcae241da74504e95459cab88ed43c858b187a3f4f9745a9aa247b92c76f0a7c4dac065ed7f9550bca1afe}
\pessHexLine{54ac60271de111d3815abe5c417bd0b5b6138f45595e3c2e203a7fbd2ae13751f52487f0ac6f43f7400d193c176743968d775aaab34acc150c75d1f8463b000e0b98a51b982aa8af8a926ee4350bceb4743776607cfba08e97b2b22c0e85ca1b151fb05f6948007b02b68db8f675aa96ecd7cd6b239ce7c1d89039b3ce166aa85d927f48339ad23e5dfeeecf01f9c90c3f77e9639af1cbd4bd4cf905bf0fe9f2}
\pessHexLine{8fdf61fd6d1ed9f7081fece7bd7f0de82ef93cf35a8a74a2d7c80658c3cbbb01bfbf180cf61fd1fc025412712a29d198f3779b054060e7115dc80b21023c8c04c23299b53be2c18e1e6bdedbbe86483c936c55923f426e1ab4f4ccc07e4f2486efcf9ab7db96ec088d96c27a633b843424cc363f56a7612a43b5585c7ef335c40d5a481ae9535091235a8fb33a0da322cb4ea8d6ec9106540751af7b928556ab}
\pessHexLine{3a29ce7a7a30a03730800534a02a750acfea689545516dea09f00cc9648d45e5191d33664624d721ffc4df0966c46a05a84381622310a673a423c15142c71de9bcc873b91cbac009e70ae3fbf40b99cb52459e778abd026980be5c5bb7fc8a8e5fc8dfc8b2a0f5496ff608b36f2e5612d39fa8bcc22f3a3aa1e3a98c54cc2b9eacf9fdcb05961dd1e5efff0452df7d850456201eb2555d192ab15cd870e0ace2}
\pessHexLine{b3bf4fa58e4a6593d7112d027680a94c2bb119237b3614021b04c9ec05c666f0410765128932a623f838b5a982fc9796ac7f44fffa0b263902b0dfbf31ddf987f67873e96a660eb9496ce3dc372eb10e38de1aa8264868cbb946c9583621036e9d6ef62280356167195b4216390f91bf00a2f30b7af453b6e6d5149fac6b75da4737d11759869d93bd1d4394e8fdb6df0b826090cca0a4b0a82b58f57f6344bb}
\pessHexLine{a0739416554fe3466b1387e2118d9bcc1cf3576e6f33a2893dc76da7f320671227eace8de7a45bc8315b2e52cf93a80a46e22c737136161c9ff70e78963c26d6211444990b2aa34d4ec5977ff85aedd03da3d39854a355d14ef151223081c115d764fb2890ce672b911353fd10e6f898475e152b68ced82e764466e3761b8f2e73fe1d14e7a08a30ebde9a78530be8fad099dacad76709281007b02d48f8596e}
\pessHexLine{40a4b27a864d2e15f9cf504a2d65d96a7f622919b3d77a48c6b1e6cfe5b77fbb61339f575b0426b9bc75f9eddf473df17b6269a2ef8a6dfde0d9126336085d6876162592bb814995941287511a937f935a03b69e71fac38d443348355b084b94a908245b766e1165c9648a08eb2206a55f46bfaa455ed5d9af73b528caccc52297cb5cd81d9f700f72875e96f0945ca47754ce116c6b77ac3735b20ddc150a59}
\pessHexLine{5bb24be738aee1d8e1fe02c922050a0f0bd02b604d8932dc54e1a65be03a9d9fb64140898d697441a96d1d50b5732b51cadf9af709a1d86e52dc660c860619b6fc9fc5a29fac6be8072272647d4af7cdc4388dc4f66e5879aab432b9065c6fbb7ae9297e0df7353978908f86d1ca1e154c0eac861a8ff2ef81205a8f3d3ceefff0e18f77ef3ff8686f6f6ff73ede1f02e983aec2f38df10ff85c757ad86dc4fd}
\pessHexLine{947e44b71d4910ed95b55b58b9b4e9ca5b240e54ce78bb2928dc5a7750b547c878881d9a5034ebaf4901d7c4b2dbfd1e09c41b264343e33fce6b8cc6d534fb579d9fc392a757bb97b10d86eee41e1456b64d9a3471ee78057c5637d9f9a602698cf3a16b920e5b833733376b364cab11e5124589c897127a65b2c2761844458624d3f26dea19d3a0bd8bcb18f573bb07c85c191a726dbbd775556836375abd86}
\pessHexLine{b61f49954edba29f1fe80d46487123006b865c733454e7ceac63b7434e27e17cc3b6db7a715ac1b2e7325fa2bf70eec0488771fb91511b536c21a05f63d22fea8c0ba099cdc7edad4503226b7df50ca96c1b84a5f5f64a59f87e06259ac163861a94be793a88001818442dc5674cb15d6274dc17a9e37ccbd4b7fdab99498f992fea6526f99a074ebc2c45d6b27717474fa55a264da005a65d7449ede178fe73}
\pessHexLine{896ce07d4f19c61849638d7bd79232fcea7cc1696c9344aa16b0ed29cef01187d7ea0bb9d59eef3d6056fd53c44d769c06ddfa566d129a5bc5edc494ca8eb5b92b69537858f2d54a26ed513cca7e7828b4e3ed75422b47dbaaf59af4b1ab0adbe89b106bed1104c39d2db5e125853b9d4749bbf338b04a6ec5c6f2ccb865efc2e8b0ed59dac00f9a64c4b9635367ec259dc81f5e7b5dc424fafee84eec1b4f5a}
\pessHexLine{e79fcdadc300c01682f739221acc4d457115f2ef89d990e35ecf1c5f279db736e0bd364e36eb1e8ceb55aa2ae4614d677cd582421a83fffc47237b36d6cabeabb4469f1dae9f34a00c8f36a3f3ba4122ea3acfa6487549a1dfe7025bd279d0081b78917563604775e1eecafb07e3cd5726a37cdbca90427b3cf4c439e3bad5ff2f26d62e49b545e3c3eb2bccf1cbc5b7b77a2813837234eff692e2bdf7e1f3d4}
\pessHexLine{f271977b30afd37b30a9901c5c5d22d2c849131a4ec372dabf9e75d0aba011460f6f58cca5f9c686770daf46c66554e4cbb245fc087fceb9f942dcc4cbb68ff18d99bb30dbec2387172e072a7f538a48b2822269eedb77e8392871f31ae62a6deeb9cc98ae3333462f0402052a0fbf40ed6c83becbdff692e6eaffadfc1b504b030414000000080000002100b9c721ec03070000ff1600001f00000075707374}
\pessHexLine{7265616d2f504553532f4b65726e656c446f6d61696e2e6c65616ebd584b8fdc4410befb5714e23206aff338462c8f6c76a588202236e2b21a593de39e7183dded6db7673d4148484428b922218ee11009f805dce19fcc2fa1aadbef7964370944daec4c75753dbeaaaec7662a2e53ee7979394bc51c44962b6de0f1e9f979f839d792a7e7469773536ae4f9f48257b92af8146aee82cf8d50d2f36e1dbde7bd}
\pessHexLine{0f8f350a9b1b8855c6842c80c91878c59072258ce445013355cab88085d260120e1929671abeb59a3cef09d252757534574ac74232c341f35cf3824bc34813880225e6a85b98740dfcb2142b96e22918050c965c9642722faf0d510b580829504c2c96c214213c340508394fcb82a491814599356631cd01afae786c2de42baed71eca1731dec94b1340a1acdd8d3ba958a03cc9f182546898413f588a861565}
\pessHexLine{8e46225933b9e4a0349ba73cf48e6e799ecab984628ebf62b82f965fe65c33a374e1799265bcc8d99cf7e17f60b1acaf59fa09d37a7da234df1925473c376c265261d667aad482eb111503b51014f515d382cd520edf65700f36cf7ef9def3d86ca6f90a1ea9ab269e93180fcf84840c363ffd4c6c3e4c4443c3cfc65df6e1deb10730d93cff0192fa58840860603fa29809fe0ee7ac308f4ef14414516a42d4}
\pessHexLine{9ef8be0ffffc6ab98ce7c57c416970d26641717d13503f5a50e2b79e03183f30c89474172cb7b3572c20a193043e22be04819e94e11dd8bcfc2371d627c9e6e59f3e7d069e16dcde80e386b90cef7647b75bf3cfb4ca6e8ce021f32ded814d644742f361b6c62b9a639a733278049b632b03f8246a7ed013bcf1f75f98d2462bf42349acd2029f3e2889c97b311412e0e3313ce29751ca1706d9a796df3decdd}
\pessHexLine{4089e291714aacd491c0e97efd5baaa5329823915a44f88c2629a74f2919e1e399fdb6742635a83f516f8879b58dafbf230c758a2f4a4929f031f95ed9e8ef4ded00aa10ab0abe73b346b022482c3e08546035b712c480f36e7887b06c1d3ba55a7793a768858f3366f3e2c76d97ae128ee51db0869ea15b9854031c2d0f3d13b9ea8efbc9dd30507a44c805559b98000c0be11acecb9959e73cc41269a9081f}
\pessHexLine{7e0417f9d93a42dc305b935435cfd01ef4f3a7b52718a90f609c332866dadcef64f34b2bfbb896eda497b3a2b1629083d7d636ed84256c85e14e2818025d481c08a032be646fa1c1fa1390fda3f4b86bdf8e200bb458260efa720b7a12dbe28e660ea06f9828771b1ea83db1c1d893d4b652a2a6a479ea6fe15b1bab5da6bc49443c9c3d0c93733b4bb8ec47a1947f37793ed0ded9ae0a5402eae3502dea97b9}
\pessHexLine{a3dfb4cfd611c2629d653df3ec50725f5587acebd9f1a06687789f09d47845db6c0536d5896dfc5f888ac75fb15854a1d5591bd518845d0cc789ac830bdf8c8e6f5c6b1a73dce52dd48e214f69b8a1af1ff49bd7155cf4af467325977a0b3c4a935e8f1adca0792f8021498c08d821a7b5b6312639f5cf2aaaa746cbb5483b589a30ed476597fffd68a1a7aa7aac721c76ed141bbfd6f983616ba1b81888dd42}
\pessHexLine{a0ee8a76de8d3906e4a63d3121763bcd05806dfec52bb43ca139cad081a929c2dfdb3d3b1076cc2a959b199a91a49e07bcbd0d014b841b3a06fd34212eef70b1df2af54e8e1b2ceafff9a8f9023ae95dbfb45320f795e7bd1a272824e6731173947c1b25dff12de889df655f173d2cf0dfd0c2b5e2ff591ceb442ea5ddebc2879dc25e12b9a181cc34b612b9b8baf055b086a4a2efcee15ee38789cdedcff4d2}
\pessHexLine{8d4f4f87f981b3d4534a089feefbb4521ec1296d6076236c363abb87613c68b9742ab018d8f5cdee60526244acc1680e5fe2e283eb5d08b877f56adc799945f5c68738b2773025dab3db16c62b4ebd98c7a8a437254e985d8836cf5e614d76d3dee6f9ef756a5cff0acac73d4fce1971e78c0a091b2c028870613741a5bd614f2db809118bc86164358f067017b0ac4c6b1e983c9426c49e7a82fdbfa145fe1e}
\pessHexLine{b2d77b28b80667a365abe70d16ff89f3a7a5a063ed8434b1cb55b78961881238c2b46d1b7323a427d2ad5e3e7c381273dc8931d716d24d500766d39ebb92db93cd8bdfdc5024db2dc516a6ae3e0cd6281aea6a821ddf484e002c8ea3a75cab697bd1e9a0bcdb81da5e78fa3eb45290b8b37436ffb6475556775bca8ab9cab2299485904b9b25b88cd12f74d52541ed57b533410867dfef90ebc1517b4f7890e7}
\pessHexLine{1142d0797f607e1fcb71eaf9e5b4e7d178c0df01a718c269ae01e64e38b1650c588660be7b38450be71e4087485c6b3b797d1b6b3cf13a990589ea55187484fea636e9d34b29567e53dc125bdf5c95487caf03e7a2570983be487a15b1c0ca2666c1b00206e086b7c167bc5d9bdb93b110296a6c104f8aaec32eca347d7d4fa806edeaff2dfa139cf3da7a3f4aca94db2cc1af876646a8bc265e24f4def5f51f}
\pessHexLine{5bed5fb3b4e456bd7d3ba367e186d141f49a3bb8e255c101d39a999ccc9aeeea60ae2dedea39bdf3285331150ad3eab569d84096549ec765bce3efaaff02504b0304140000000800000021007f34a2791f0a00002c23000020000000757073747265616d2f504553532f4b65726e656c4c696674696e672e6c65616eed5acd8edcc611bef3292a080ccd48b323ed208740d61a59cb0a6078e50858033a080b82}
\pessHexLine{33ec5972c321394d72762859400e41605f1318393a0701719e20f7e44df649f25575f36fa6472bc172602011a45db2bbaababafeaba855165689f2bcbc9a27f182e2559ee9929e3d393f9f3e0eb4ae1f675aed6c3e0dca2889e7d3cf8232987e9e96d3a759f8647d00e8ab6051c60bcffbcd0bb5cdb3425d90852b1436b2d4f3ee1ffdc2fb253dd9e6588d4bba8ecb54150525f1b28cd34b5a669aca48511ee8}
\pessHexLine{320e92a330be04d48ad90e34fd5ee954259ef755a40a456aab165519cc1345ab202f48ab45b6519a2e555ac5a9a24c03390d125a6449121738bea0a5ce567240799d7996ec9121cb67af0a8a533a37ccd2afa6b329e12c10488b525766355b52603961f623af580549427996839840c405200a853b04a52283596930924116970233f58eee7b5e1aac5491070b6554f085103d33a2f0bc2c57e9ae6e3cf08edf}
\pessHexLine{2b5c7615c469a8b48f9bf849502b5dd0ab2d2de821ddfcf1cd6b1af9113f3fa047b4187b843fa368fb40566ebe7d43db31bfcff0be05c48cee028a1e0adc963e0299138a97b2b76079a578540984bea5233ee384e63580e7b5bf080a555064092db0f8af7f5201bba017d184d86014e4ecabb59f2dfda4246622ba3060fa9a5ec4a5e24de82ac2e610a3a8e67ea192a5cf0b17c25c90e749ed20fbe8e34f285b}
\pessHexLine{a9cb804dec080014401169a9f48605bf24c839a5846dad8cf0545ec7103b5b825841554c48ad2b806a55c461a50a2fd0ca2ec126c378b98469cd6b581d6c1c2c64698b3a2528b3518ca0f83df5445a292b25e8a7ee69e87605d5dd7bed52182078a56e572c1d302680469135ffeeb4cb0b37dffc80a77b769bdf6afbb66d95cbda719a19f8162d6e67133a0800d6c1dc0505d02ad801bd023e5ffaf1b268d6fa}
\pessHexLine{4adb043a16577eb512f97cf7daf34205b5a904de98e9e74a0c641460f7b7f0d115ddfce9cf2c470821dc59fbce8a21a6ab660750a5a13b36e2c72d011400e288ae85b60acfab155646738548a07eb75c16aaa490984a393666f538ca10d53878b48c91bd735570fc12eb40bc58c1f9e382230e4c8fcdf012d653542b632b7c31442785f590ddfa5910eb0f72b5111bd8433acbae3fe3c05908fb65a3fad1ce3a}
\pessHexLine{fdfbaff4699625637e38bc29924230188a693b65c73ad959ad659503863971b49dd03240e0184f685437cf7c09892607a8dedb557bd0e8e19d0e44c0759f6741ea0e64db81b41ebcab19bfcd1f3fa58eace722aab0e3de7cfb3778bc5d6bc2c421a138a28743aa3bf1c421c6960ec714975e4c94b98d8d7a1fbd7e0f7413bb5cc77ff416b31064721e7b18ad718c048e9eb30f22f4edf96577081427e00c3a3d}
\pessHexLine{161dc9e30c01f4ef707aadbe50750fdec29d1cda9ab5a1360a360a51539204d6de96439ae05b4b00e618dbc4d750b26e96264cb14a975912eedd661086b97aa148ad29ca91c54c4a6e4b9d4ccb5db184f0a5338aac844d84633b1d01f6529fea4b7aa6b370ba2cb03c6e909897805ed89b5fd8f088c30e1ec3186eecc98e025b6a1ddb4680ab38ad8a03c677ef76e321a7d5898e4837d2975f4672f4b5fdc779}
\pessHexLine{8c59f651080aad0f733db98e493c5c856a852a32556157d86e040bf914a50a724acc9bca96d62851c03617388b20cdd278c18530d7915c2cb75988eb6e53767eb81c1431c2cd377fe06a6e26b1266c0c6314c58c1323145c312423951624be2d7dc9daa7d916abc84dbd374950efe5c32391c4d3206fd7c134f316355e3ba1db4066b62678829ea326584a1cb68d4a97312a7660518314a0f30c0b22f5c2a887}
\pessHexLine{7b057407504ea396260d0d558324a4d1e0943f5315fd3f7bfd3cb2d78e3f070ee37d7b161bb260609c959ec1e922246866f312098b6ebeff01867067c2d1fececdf7ff707964afa61af8a62496c329ce96d7ec991d05dfb893ebaecc87b0615cf5cbece85ac3a31b37953c1b973577ecf8adb8476f8af5666fe09369e633811ef7d2d2adbb966ebbd3c0f5fab7c63ed7b6875b0bc0daf66ff2d6f56d6bdbb7ad}
\pessHexLine{c7b2c02f8d986df670b5d6f8bb7636dd106cbdee120b84290239d548642b55c60bee53244af130a39988b4ad316258bc417269c7271bdc9ebbb5506d6233d0e88bc9a0fb16dd0fba535e9dd219dacce756605624a7783d16299db214cef0fa6bf8daa92c9d8d6d103943ab6696da3e77c1a00b484f8098ea738303d063a4fcd3c647a4cb36651a43cbd3f3a66bb629be373e38a55c239f429e011bd64b8502c8}
\pessHexLine{8ca2d0ba4a4ecd321d2207973c4308788e952414cc8b4ccf89a3e2baca4ab6f836d10679aed2f099507dccc80547e72e366ff722388d74d7b10eb64cc25b56294a8f934f601d11ae8a562ae2a18d99d668d35f3de8ba9a3e03bec9568eb4d167cacad8992a0cc3c32c706c5966ec11278b46f816db2182d8c6462d3f514831f1d6d0bbc2d3947792210c428cab3eb07a934d3c6ea7b9ce72a5e1b3b3e9f1c756}
\pessHexLine{9ffd2115df4d8464a754d59c6b56e1d14cacf6599cf0b1765cd5114a32a1f44828f54b3a2781b871bc1e87c740079906dd5c5018e4cc1b0d4cd22487b6ba3f74ca045afc8b5661b5509f970af20e439f2df7c212e079ce404633e601dc0d2afba43431437ea2c80717a15ac4a1b2697c66ca07540b7b76fddf30a8bdba0fd9e636c39ab88c9f0f002b5bd2485107dca440a673d65befeeb9de7e5e1fb9f9253d}
\pessHexLine{de4bb23ca20bb079b721f966dc7ac7220ad24bb54bfb9da2021fe4db095f0fdf87c55c788d2ff43626b4aa121f09f2e280a0c2b828e394abd31f6101af5ca5e5f16b7759a9a9d8b58c812976ea1534d75e4d8523d49801338e6c9fcfab7959e76aaab6a509bb78a0ab1f1b950cb294b4f541e4fad690c6b5fad56e48bbf21a7f0777133ee5a2df260be9b67917937939f42cd8cf4b610a2d40171f77e29b2ba2}
\pessHexLine{e3b0abaed93721a2c985429f469b66026efb16db91eccdc2376de9b4e1fd0dc36e006091806ebe59881174c100f4ef637d5a665f06e5c468b79176186fba1642e05812522e61cb479b9c2af0bd41053a4dd410d11c7f5fea878e05a08f5afc84c72a123be12ea0319eae720d7261ab0e0615c6a42863764cf0b543153e66108d06a2e3c055a90f2f403b151daa890f09a512dff00dc6a6d03768279dec44bc86}
\pessHexLine{fbee6ec81c5694a343b2b5bdf3f9354c886dc57e926babef86994266e92a2d5069153b5f689a4f3183d2b341f45b3ca9d22bdaf43fbc983abbb2df4736fdef23957c07b94bd68e64dbae54666538b4ab5a13e28a9b73aedc972da092cf61066c73186c2360698272920b653b5568be90426ab8c3461db5a576f3f191db9e26ea890033fc90af0c771c0528431b4f7d9f49cffba4efda99c05bbb441efbe0ad7e}
\pessHexLine{78b0d5e7acd09979efec3a3cd8dfefe30ca3a263ea3472279d1d671ab9eec02a88c7267d755fccc2f1c4339f391df9eaed64b76eb2f2a52eec7fe0189ac2fb4e96fec74dc235e9ba65ee13486e770f778c9539e7383d6f0d3ad3aa87e391906de6279ae70ca7d8281f4ca077577e9641168c2fc525e0c35ecf32bcd1b076b86813e46ef93da1fd154752742ef653ab3b2d984108874fc7ffbff80f504b030414}
\pessHexLine{000000080000002100b39def55a8060000d417000029000000757073747265616d2f504553532f4b65726e656c4e6174697665536d616c6c53706163652e6c65616eed584b6fdd4414defb571c56d809bdcdcd6dda2a25086edaaa11c9551ac3a6556b8dedc9f5a8b6c7d8e324b708890542658bc4ba1b24e017b0e7a7e49770ceccf8711f49f39060d3b492efcc9cd77ce7696732ae53ee38451da622029115}
\pessHexLine{b25470f8c4f70713a6c409f73396a6e33a9e72e5385fbee46785acf82bb0f4158f9490b9e3dcbdf3097c9b8b6359669022db9daa60118750d6795c016e834a38b048d52c0516b3826443ae5540453aa08a124ec60ce0ce5dc7c959c68d0c6dccd7bccc79da33c9a733c79105cf619795e56c57961c766586fb6a2ccffc22150a7cc542813f6687a53c1629ef369ecaba14bc840326f2235ee12ae2636dad9139}
\pessHexLine{a9335e8ac8675991f2b2a1a8c09860f5ecca4a8131cdee3c39e3514d90f4653daf59aeeacce2e3cbf404153f9b85a5885b7ac7a9b80a6441bf216367cf382b55c899aa60b8b5417f0b04473c7acc0b95c088ce9ca214274c71821981c820aa431105b1cc0482cc6370f7601bce7ffacd836d07f06fb8f17ab8b9e6eead8f36bcd72338ffe5777b357b638def40e445ad0e653acb51107a0e85ec403843090943}
\pessHexLine{c725050a9d936117c32d22448183429e06290fe8518a69a2c00d6720333e659efe19f348c4dc4389757e2cd3f80a5620ad16b07c697400f206ac142ac9b8c20075c7a020b407d060a0117093312ec7daecd1064131dcf0d028b4711b99681bb786b413e24e68771e36dc0c37ad5c3a19de5f73c3f5a1b77eaf81189d84725c7a583a77b4f9e0fec3b5f1eb112aba21e4d10a64537eac00af335a74cc70d131a3}
\pessHexLine{8bb87b6ee9a4a4224739c4b95286e1efb1b68ce311416b556f3ec0085deb33ebeb00442c8df40f80c028e8fc600893ee7ca79333ece44029f2e99c8ca0b12eab53baa179e00d034405295951a433c00355b2bc42e3897e3e1b3ca4751713688f6ec7cfd093e458143917c92bb6da9fde72a0963c92655ccd45ea046291c13ef88b613ac1e544dfcda760f47139ec96fbb8dcb7b1b9451b196e9024bdd5c4225e}
\pessHexLine{6eb2e6eeaf6f7a14a293f5cd352459a798d54f138df7efadf9168485a0cb86cba8021ae6560906008ab5063c80e558f0f75678c4d602a32bf19138c760d370380e53aa14618d78bd4c25060988b2c4d6108930c5d6b3972b3ee5e557e9546af4066f74017eccaba814a63c5e407240cdaeae5099cd3bacb15172c48f53d3c606264dc742558e7382c6305408df67c61d3f384ee33e232e8858810114035582a7}
\pessHexLine{982a88f9cfbf9a22eb263171bdfb517c06069c1844bf7298a30df81cb905d117bcaaa8cc50eb623992b3f5219ee2fa501675caf4c5622bc26f8af97c3858f9fe01eef94bccee1590a3cba0e968a236c81b942c166756f02927af55f6b6371287d1c6f38a8e102a9bb72fd02f174ab33e5b92d40476ca153ca600bbbe350d3fa5db84bfe0a5bcb615a8d85ee2fcfd9f1f60c65ab92c6090f34fcfdfffd55e4557}
\pessHexLine{f728913864c163033e3e9153e806e263aee0ff83965ee910353c15cfbfd1cb86b1f1d7450256cf2c360b765901ee7797207b11261690c688083b5acce999ca535fbce5d6e62bb63f576f504a9222ac53effee8db7ec05955637168ef30b0a595ccbf8a09a6e6cd2999ab7f71853331c83ca5c5ed828db86f00a8b318a45ac6ade3ed7ad176cb58339d403782584c85869a5ac11cee5db7213a5b63bb82b10c4b}
\pessHexLine{94b07c4a2674443b588419ce42592b8c5ae1f61c0db97d4e71334a9cc2cb247bf5a899445b9a4776de6c872b59f42c2cda0a4bd3104ef6cb861ab68a982add7382900090c73de6550e580e5cb7850f626af7644bab60b2e09ca02296eb7888465f9b59a63976798533ca1b6e34bb47ba7b5f985ede32c438485b94e7a1a4c9fa82661cde54d5c3054d91cc2b55d6919225aefef9db4e71cb2f0b01cd7db7b286}
\pessHexLine{26c7c01640b79912b4439ed7bc9c69172e8447eb84c6414d014545088ffbc15125d02fd91078e672767297537a8ba12818c44cb10185029a39dd5c01d856d7c65c7a8d6ede763be71323e52b46ac19fa31cc355ac96460e768bc01be10d81585a5e779666545c3fc8b42334caf188583f61f86348143b7a1445e9ac09a6f0681f954f07116fb388bfd6fb398365de63c2bd4ec0a75cbf4f0b778d379d2cbca7f}
\pessHexLine{dfba5b4d7e6eef4b5a97e54d365d2666b92545dda1b6a9a924d31a41f51b91ae469e95f469aef9d0a79292e30b24b65a5b2bfbd9b5e85ddf6b0aa37b5ce730a6ef1d3b5fd8e6d17cad6b246bdd5cbbd958166806ac487acad4836e5796ae3f8662b25f30387e9c1c9727c7ff2c337a5fc8faafe81feab8ed57a14bb3c2f418d36445ae104e0aa95e275b1146d68aae59afb065acad19f78c694794241a0c17d6}
\pessHexLine{9b8ec3b1db5ff651fc5f504b0304140000000800000021004b47dd6b5c070000431d000027000000757073747265616d2f504553532f4b65726e656c536d616c6c426f78426f756e64732e6c65616eed595f6fdc36127fd7a7983e9d643b8ad76ef39036406bbb458cd6416ae5b0408d78c195e815518954282a6ba72850144571778f05fa780870b887f66bf9937486a4a45ded6e62376951a08993ac44ce0c}
\pessHexLine{7ff3873f0ed7a5ca9a820741d54c0b9182282ba50d3cfe3449e247cc88e73c2959511ca8cb4f2f79da18a164e06570184e98c90b318d0f582dd2f894b3c23d06c1c767fcb252357f0ade72cd53ab1ddcbdf31e3cc939a4aaac0a6e3848bb0ed4b4d09da9ba04de2eb50342a64593093903616a60a9695881a64c53ed0439abc190a18289926750a7ace0a861079516332151184108b27f4748c3675ca340d598}
\pessHexLine{18eedc0d02c94a5e572ce5cee1cfb996bc681d3e508dccea2050159770c8b4be3a549ac321c2461c289054853090183615f870f558ab0b8100ba81cf54a3052e78c2843ce535bea5dc1bb5361f3525d7224d18c541b71235b8b8fb750e556dc00333bac100e885250e3493697ed064336e9cd16eea48a06726cdddf0970d93a629ff29c585d265a28ae7086c5382030cf04455f40c25bb7cc8993653ce3001a3}
\pessHexLine{0f76e9cf40e094a747bc3239ecd35cc08cd162da6066cf0a853901a135cf9a544c0b2c876397864f8a19a6c8e465fcb575ee88d7a916cee40691132ad5a60ec003ff42b18ceb0e763c6d44810370cae66e0a3332d3ac8c5951e56c7578ca8d1d3d54fce242a4824bd34e552ccb781604cf99160c61c33725dc87eb1f7efe3608b0bab00e4a70a026b61821cc80a1c467587d255cfff813c94610e619a9fdeb3b}
\pessHexLine{b1037b70fdefff430622420700a75837b50b1fa1b620f98ad7358e4fa9ba984471b63dc2597c7facaaa660363e993791384ca4478f23bb42d2da4f4e702c59510e6f90007206a123440b288a35cbc4a5373ce762969bda7bfbbbcc65b85f654d53182a6b15e02b4cef466b3ef52b9622b86fd59147e008ee3f80dba369f58fd1a147fc2baed5ad51e0c2de89eb97bfbc4679827cb41a10c9ff71fdf2d7ce9594}
\pessHexLine{5c497385fc09472ef8f8d932192635a7bf272e1f8705ab917259d13246ae44ca63a77edac8575988e214f965dba30fbd85c79a575a2115d548bc71856f4cf331fa62c9a835d7d6411a0b99f14bfc2cd43c112f7814ef6d8f5a9ba3ddadf0a84ff8f628b2553a42a6d80a2d151f10b353a1efef46e7fb5b09f93ebd42f5acc69306942ce8e5cd324cdacf5ea1bd21b3c1b032ac8d374ef2ed524cd2c724bd142d}
\pessHexLine{3f31b64e61e8f03d67a8989734e2b9a9df67ab8ea53993335abb177a80dcc50c9ae88d91ef4be9b3d91bbb1c819ec3595e3efd101a79a18a0cc78f7b941f822af98c75b6ac0f199eca767652f0c9d0212757a96ac185aa632e7c9c23bbaf7ae2d40a3523124cb00a677bcb386d293a294323748eb7c76d7f7c901ea15217f4bf5b2c41626f1143b6fd81a5da93b8e0b1c193b7b6601d2df6c50a67e31d387e6a}
\pessHexLine{47972320115f5550bbd166dcef9dad6eef380ab7b581ab5c1884b2e82159085f63227aab1198ac8980f4deaf89c5cd83e16b9fc0bc86c026e922edacdf24be7490aa9c7b9b796cd9da46125bb239a5b0bf3572a4c47876dc43161c2f911e00ab2a8c9b5dd745d68e627852af34b19975aa7b5be3561966a99233dd093dc07f7e9b22d285ed35276f9639f9dc7527688f54b0bdc220cf7d114ca80e2d15ec7546}
\pessHexLine{c65dbbd152814bf9d9f8e970db8fd1244a0dcc3bd31092264f45c6a35e619f143a44fb6b10690a2ea158a79f38fdfd56bf8b0f2164d050deacc1b229c8a0fb401743148e50bf27c7497f56594338230bbc5510e5af348273a5bf769df8dfa91bcc9f35783b40a240ebe7efdb3587f050686aef2928f35cd4740d209b9817927eb8b5de9d776de61fda66860be53a24ad4dad266a59f34cd3ed37cd397d75109b}
\pessHexLine{5cf33aa7e33f74101693397421896c95fe375a20c170b47b7e6fd78faf3685beaccf47f7b642fb0d43fd4ce3161b56cd5d32fdae731c748e168192bcaccc1584a79637079dc3c2d9e431be40c0cba20bf657b47a64c65e951dba9acb27f6f566c56593c40bbc90a3fa1b17d9abba667748b85b7bdf66baf781a50e600bbe57f7b8fcd9d47d8b62f753dcdaf44263dc699b4d7704da92e4702d892df97db8dd76}
\pessHexLine{f5b1ecf7d802c8bedf5b02f8dacec5a7379c3588bf4d8c5b286a6f7be02f76c72b973968ef08bd23835671a5733cda8174c7adbae3d6a156d2de505cbaaefff3bf358da5468ea00ee777456c959cfee0c8f915d705b025bebe83e197d8804e4a954d5286cd269546dff6d0111cb6348a07fd06a510b7d1dc361909cddad8f5cd53b785edc3844d6ba5a73c5ba1db7699c4062826cb13a9a4e43398500fe5dad0}
\pessHexLine{700d665feed142438ac946e88b3e7bf3be895b3b35bad79e87c3c6f0fafbefd6adec1c776d91b5d7791faded23a901b731a58c74a7d330317da5ac26eea62756dfb97b7669ec25de56727bd56259464ee2c702fb388c04d95f1a50b3bb33f477cebe2a5e11cd1b42f51b4798e57316ceec256f73776cbfdd773d327d05feae457ed722ffe55b645bb37f6e771cc5e3768bb446df5a7bbcb93f7e0b117fe3785b}
\pessHexLine{b6868757532db2fea0ed9f3aea4046978abe971a52ca64f1c76f91d5bbf9ad1bb12808385adffc1bc2df00504b0304140000000800000021007c1e5cfed6140000eb5a000022000000757073747265616d2f504553532f4b65726e656c5374727563747572652e6c65616ecd3c4d8fe3c87577fd8a327218715bad995ee410ec4e7b33333b0b18d98f8627c01c060d9a124bcd92284a43523dd3eb0e904362ac}
\pessHexLine{0103490cf8eccb028901df7ddf9f32bf24efbdfa2e1625aabb6713c3d86991c557afdef717b9dee4bb928f46dbddac147326d6db4dddb28b97af5e4d5fb5d94c94a2bdf9aece792daaabd8a27fe275c5cbafc5a2ed2ef8266b8b52cca6cfca2b3eabb329c1997e556e36f5f44b713d1afde31bfe7ebb69f825530f367cde8a4d351a3d3efdc5e8efd845cd17e23dcb6ad1166bdec282c5a6666dc159b3ceca92}
\pessHexLine{ad11f9ac662b4262347a06d7b6f299669b550dcbaa1c2ec0aa79dbb0192f37ef001867f3cd7abb6b79ce16f5664df0b279bbcb4a262ab83e1dfd335cc9f9b5c81019c69b56acb39637f05cd5d69b1260cc445b67f50d6bc455057000e04c54b4bc61ef0a38d2680ea7ccf11a6ec7170b3117bc022c9a36bb61efe040a2a29d7371255a36cfb6d95cb48237d3d1e9e3d168b3e5156be6f04fce9e8babefb6bcce}
\pessHexLine{da4ddd8c4655b6e670b83977e9ffaaade188bb9aab277dfe7db5d9d582d7c1d58b7ab31025efe3b585f322abeb9b171b047e0dacc866f0d06fd7ec33f6e1dffef42fa351ce176c5b2242e31c2e7e05e75ab30fbffb23de4ed858e86b897c827d763e62ecc30fffc10af8ef0f78afe1ed745789eb29e0d3029ee3c5ae82bbe7bf84ff3c652299b09c156a23e2eeabdd1a16059bfdd8ddec47bdd97f1db3d9426f}
\pessHexLine{c6db0ccf941d3e156ec4c61913f257c24ed958d22437d724cc673d100d142b77b06e34021101caafd9b314447f0dd2def73c9c930174bc794e271613361ee3f6a7ec4c923ed1d87dc26ef16cb856dce2a6b31b78bc7ec7de3c9b580452fe36cdd65b908a5dce2f71c1a2b408d1f152d05e90daeb1ede1778f1c30fff8ab89cb10fbfff11c911508ff07e02a477e8a510cab6dbf246f30cd518b783eb02b510d8}
\pessHexLine{5514f083bf07dd65659b6e16a9fa2f6033bb8173cc45ce6127047e26b129127b80c5ae2c5310275ef30a4e8206e3a85348cc679bf7aff0c9dc303c6127b0ec1cef5c6cb6c031c54c7daa22037215df034c97d5f6e9734058af954ce9e7080303b4deb237a4a7bfceaad56b51e59b7753b368c2c25b6bf19ee717b8d94492fcd2e0e4891f1124bdcab61e7245ae04a5f8fe92652d2bccc3fc2d3e9ecd1a44f27b}
\pessHexLine{5e6fa680d8b8e46956b5a2b959af01fe186f579baae2572c4d127876b3e6578e941bf546200b518916183344d98916d6382c408aa4162cd52231bdce4ad4ed31fc9aceb3a6fdfa255c140d08cd1424669918a223b2a1f40112e94c2ca5b558b214ed451f2078f6a7bf29215db26269f9b4a900e21b0572cdd7a9b44113e65c42db346160cf9172b964b294f1256cf2751b42672b56ac90fcce4ac48cbf6fd918}
\pessHexLine{1cd655fdacbe9278bf354404ecdf2241127c308eb0e4ea1289bcc4a5681ce95fb4749d2320b38b6532fdd4c1e2c39fff07febf948407481ffefc97ce49593a31d88279812551642296a706b75c0bd8e690d7197b22606445599b7e7138a7757a251170e5424222f63ebf4a12143d2551bb6ab129730949e9cf87dffda754cd6f501f7f9de5e2fd54ca6faa0296093bbcc658e5c7a7a70ca3168c6c4a0e318731}
\pessHexLine{6c1409e9d88739518968988078441e0fceb3e36c2daa5d0352caa70c82105f29ef632af7a9aaf5bfe8ad8aa8b732beb450d712d2ef8e8b950f3beeacc79e20d9804a2c7f84ab8fe5ac672f635e04c02a71c1a8629f8c18505bd83f70188fe0845d9fa8956bbf5ce023da506f23869a8dbbb651893b72a15f2922dc51cf31cb8e3d2656710f78671ce723f3e02303d49e16ed664aacf4b4de757e0a12442e8f2e}
\pessHexLine{f5a1f9db4beb5d50395e5e73375c370139bb869403920a2722dfd41092572006362807d23523ebae819eeb4dd3ca4c04826538dcb5680406c6735eb70260a386fde6d96f3c45b2bed5c917d2d96607594a4f9c39eff83d3af8b8985b45bb9d631487cad613ef69a5bb556121ac07a57222407c56868e5e2ca8434e24e53c2be78781a87bb79d9b0057597e0c01d09b96a48929fc046f9a12e8d485715cec8aff}
\pessHexLine{eb386cb985ba2b3d8a60855017f088880c9cf0525d92aa0517f051fc07a24919aea42013454b74477be6c5315e66a24ce3c09c6174b425cc5c1be8ed0cfab1bad3d6327ccd88dae3a84d4d3a111a6e0636b56fbf63fd00e12e71383f92225a188ac4b1928eed47d0d295c6fd588e165a5c3a5eda52c560e2386d47be9add2ccd051aa4d9652c60a4e88bfc7390b3a89d0075048cd97694be7b2dc36012df7668}
\pessHexLine{dca7f0016f89aa8a36b104a16bc4306325f364f8261632ad465359f57291970d674f12e739a3d40d2632a95834ece9e7bf54061fb5cf68261bffaa6aa780c60b703856292fd150e2f24c45dd86971397453a00c7c000147ec230732193c07668d9b114a0596363a7d412612f8f3abc1866d406986313e7d341c805b9e60ef32519d81cd01eb36d719bb8ac2be83934817ba91c66745e6640f1bd50e611129a0a}
\pessHexLine{9d623ed0428e5b0fd71e837502476bfb0ca55f78b1080c3494510cfc6348245ab29b8ee1fc84b5013ebe0df551d96346a3d88c0bfc53aa7cab052b389d46ec3c6260fb696644304c5c02e83e11dc1da44593c6a2c5081043cde86ee7fa446ed4ae023660f4ae29527c5ec77304ecb2632d034adec1604aa11f4268f88910dab002741ba77d9f1a7799af995540cab7c70463c232f7d47a90719539031a585a7e}
\pessHexLine{6e97b7bd96d8f050479905c574858d3263d6c4c662cad9d1dfb9b4d97315b11b738e01372bca8d295d40d68f4bcddfbb59d32a1836583b68f6d57a2d482e5879a4214e0ce85ccc23095381616fe1071da64c70f7a8e5c4a6508335d3200772e90677017e063d14f241bed87d58fbe59300c801218a817003755f24623e3ecdcad24fff0aeef9ed2ccfddd04ba782fb9cbccc0d33991c524a5cc40a8f844c5fc1}
\pessHexLine{71e9d88942e02f01145dc60a904b2f925d90e15d38cc1ed89440f8b8ecbf89774bd99e086ac9a10c684e2f2593160e1bb43804c2e02e390999bce8958400b9ee72278f8ff2987e685df5e36f8a64ba55d3909fde0d1370fb610c10a820cb2085a44f8c284cd005b48ba33a5acc75fe587b718246079e72f50302451f8d5c95b307f6ccd048abae5920298ddca7e761a73aac811881c187ea16f0180fe8a1255e}
\pessHexLine{b94a5bf13b96c0bd5b120da9f25a6ec83c3413af51a4d0c53e106eeb70dfa3ac6a814cd8b719c0876817eeae2fc35233e604ecb795ea785a0e8e2b6cf5246e134fcbc113e0972d452ae324bb2d01f066379f0f026e84a40a6bd8624a40cebb524355b85778d30d414299bcec96a8a5269df5c97189a1dd208a44a5990a8404a34af674cafa701d2ecb1a1f23d1fec6cee3bd121bb4554a75f8c2089ea9c193f9}
\pessHexLine{a8370da663aff830fa8c9f5bdf29b121e2e88589cc3afa8e29f060cfe9601dd63bf9868314464a7cbd6d6f8ec34e151df1a7dc2e6019791df7ec397b9e4cbfd57b19868265af3836862c1f26ec8b54b67d64b6fec6013389889d49cc9fdbaec742d4004aafd52e04b6cbe605aec53a6dcddfee78837775a9b69967a5ec7420e708c60bb5f7c353c785403ced926b2daa47de65cb2cb80f07769bd72eb6291d94}
\pessHexLine{370f8e352d89cbd7d8a797423070374ed9170f978205ef9efbc091b5f2f5f41cb1e568a832e30bf837fda8ac34ed44a3a2e3022f2dc1f3f5d0246a0371fd7343afd94d4ac345d92f5831cb7243c125920c81a3db0f28e752d7254aad142cecb32260a9694e26e4b20707273adc594a24d027145975c5a38724522d55506d38566d5a2c4a41ce76d56277d88bb87d09969c7b705e15cfcf28857fca9e771abf71}
\pessHexLine{66b94cb9e215afb3527caf93c0e8d1cfa9d52649ba56f9f27242fc1584f57eceb3b0d72dcbc85151563baa9eb8ce65903525cf6a9549d7fc1a439f626d0daeeac78185f822d5230ce039be4813c2ddf4db8bb5717b99eeb861f0636dee5964b9edce6118e24e2c003d963604c1604cc9909e2890ff027f3f97d15ce27bd12f7136ae418e5fb8292645dcc0f23ffcf0f8c31f7ecf2eac23d866752b00a21aaadb}
\pessHexLine{b5d8b893c8004d69d02f47ea8806bd849515cafc1baf59e7e3206b030a95dc56882ed47cd105fd4051bc90c206a2971bc1bcc0ac400be0a7d29efa4744b09847c52e53b9096eaa48dc82ec81d1730b85ee0409e999e872e36119792eec3c8fe75c945f8a6b546db158a856192b2e1234c8f04b363c948dc1a0b5f750384ab20f1a88f4736b0bb11ad74b3c8b65d7949ab3f27e64c20aa47e66e691e7ec20cab8}
\pessHexLine{8b979d4830b98c3031cd803f53d5626c78b9409142b660891844d99859f7f263da5c226a2e93b505609695b2de3a90fd26e4f7d71a8d4654f54171ec0c326508ab305dbebef416d9b4c93db61901c2aa2688c104456d22914427442afbed6ecd6b0161985440a61af01580c0a1c253db719713be6c5667d5bcf0f4542f4ee5bdd419161e5f5011ea357be9d642a5d2cab2ee85ae0b4bb92297f1d2dc7d893f29}
\pessHexLine{4a844bff00647de968b3828565c7cf6013650200630c8573c9b74f10855396250a9c7ae6352c79ad4021234f7027bcf414f0fdc4a9172bd9e1658b05ed3c80f72961141604d778c56ddc34c5e61dd828a971a7f09496f2c4bb4780ed3d825895a2227a1a5cc0a100267f6f68614f7af18098f46361fff6aa35f9ddbbdf4167a4af3f672ab0dd945855f2af786a6afbc7347494501ce8358c0b4e42204964b039}
\pessHexLine{d0ff712377efd6d08e84531af0e1782d82781978cf444a606c0379e919be80ad0ad960ea9d1a0d8b298b6810f963b498e2d66a7541c5bf68229913ffa7afae145687f5646fbd02efc443c29bb074e3215be33daadae1ece69668e5ce091513fffda314e920e6ff06ee520e3761e81e1759d9a8616575da9ffe3ad6072ee85f422f2441e2f913b7951ff402d45ee8a1bc60b5884f55740b6e596faa7168c8a2ea}
\pessHexLine{9d63094b72aef6c5ab72d1d6df2410ee7dfad80be4b2d76675eb7847d3c2cf6e9d6306453e3bf0477be8b724c69de29fed98876de8e1279eb03d939fb67c484d3dc34b357366b9b3d70f9865b629624627f5a9f701f0c9e33485f6cebec51a81b63e42ea808a99daa4cbd40907004d92a91a7ed741e803110807e669c8cf964c9d78a2678a56be6ce0cd4a997620fa8766378bf48082a12cb90d1248b37b1f79}
\pessHexLine{9da9913e99f54753cdf4a977a447c3360b47ed9cf65cbf5674c22c3d66719ffd987b54fbb687e7ac3bc755dcd49319414326c309762286637e20e1a171dbb4217d1539af5ad1def4874bcbfe80c96dbf0e1cd5e8beb138d518bde672c0d3f6eedd494ba4d912077d8ca6ef9bf639374ab0a417c102df8017e3f15ad26dd79d475ad3c78e89626d492c6dc4966d29668bcbc9391bc706ea8358add5408e9fed51}
\pessHexLine{47dbcd1c24da034858783e2c651c0ef25509e53bfa0144c7b779a8c0f6dd620186e3d2b3339e331f32fa047ffabd6a9d12c3f91c83624dc45ae4392595e3bb4e016839b47c46aec7e5c1772ff7d88d0d9338c742ed1d890d8662d56c97b12aeabd85465f91449b48d99b90045d06a3624e76a82b825a0e580eb128af1bfbcaaf4dd6dc42e08d19ee0fa7f78ded1a38fc69e2a562a2cb0bf8fea19a375bc627ce}
\pessHexLine{ee60d46e7f1eab169b6753f589337b501d1816dea05a89a931be8f6ddfcb34ef634aeef6390669181149240d26816d3e09236e1bf79d61e5fd0e13766772c4ce7f65489adb54dbcf3d3378e77af6657ce60dd2f97334a73dd6ce9bd08b8ed49cee1f9cfef9c6f53850820b3260f1393dc20320036f977aba4b37d1c3a93cefc1de55ee48a03bc72775efd8593e7c9974c0309fe7bf7b7c941b8c9f1a0b796f13}
\pessHexLine{cb064de6dd770cd0486c7752efb47fd8ef1021fa804485fa9801c4e3a707e9877228fd638441b2109910f367cd507ea45b22f9f247441da1d106f58186420f678327f716c041fc70d8fa20471b30f19afc5f6ae59d7471be27ba3eed0f997b0e14b6a5f47b488552001334e96e3015c6c98d52df181bf903aad1dcece7cd21ad0f4c202d35d996b27dd92d0361b79b3b932b1e663de3487d452895f91d28cad9}
\pessHexLine{c10ceef77db6bc69e47bb626a93fa1e180c8e000b7b5769370a28ef796d46904ca27bb94421e1984f21a76876a6740bfe08310b12a9e2ef5757b8fa25431a505da91d992ab611033e0260e3453c9e409761e40f53ef85072fb947e2d97aca788f70adda9b0a3265b44695b8bd45d34135daf0c47b0267c842298fede00be2606a61cedea594e035e00311882f1509433521f0d4d19efe951259f386a3d62e88c}
\pessHexLine{1bc4a473ffc3bec4ee99048ba34b14baebd4d7cfc4eef1ca80d0c661a5946c85d6638569dcea209935437aadcaeae080d88a3642cf1645fae81931b1ea0e8ac5e6c47a78871f230946c5f608191c7aa53f4e109d195be1d058cfcbb192eb34bdf030de6379c87ff8c9f90177a09e814c49ed078425f9207c56d265c25ffdbcf7a5a35b45d4a22127bb96aaed6567bddec996f92dbdd30a7eda4dd10abaf619fb}
\pessHexLine{e9af84d413a7c6ebbd0bff1536efa6bc14a0aef219a0424250a9c1b5b270c3660cdd572fb0ad2ebdcd95b210ffbbcd306577dccea85c097fc56f3f9537c99b937b599a753670020c255df02b5135b685e4b7a2101bf5325a0bc7d2afa351c6a9c7d880890ea2b8d069deae421c3e77a7174ce66abb976f4d8b528433cc57bcdae1c41ea99719cd61eb6c0588b76e3d4b7e070300d2a7f0780d4a9255bd85ad89}
\pessHexLine{3c227df0a5e6399f43280440c0a4e482829e6dbdb9e679a4e0c5f3d41467caf6e3c469478d4238d1d891530f878dfcb8a72edff5a1f729bae9ecb0d73cf6a1217d46cb9e0e6a43687dc2a215598b3bed87e316b336037ee1309758827bc816e044c041c461926f1f04571572e4e8ef5e6ec68c5fa70ae87904fde62c7dac8b6a8796ecf4691e547bf4d3f8b181de0042e29092b7328fd8a10c39fc65d3d2a7de}
\pessHexLine{a7db5c972d0759f60d47455e671de794eaa28ab80094d9e9d244ce2f2df7a6ab88640fa1d172126b23390475a28e29d2da20e0dee5e9a7d43976bee5f3427fe4ca99f573bfbba33f123ac70f579ece321cf6f53f157ac0cea961df3bdaba4f1fced6c195676601d5def573ee58a22ccacb5aef1e83f0ffc472dedb1c3965f8fbca96498764f90227b9e7b290017fedb7aeb82afe3588a73499397f38fbfb90c7}
\pessHexLine{fdb8b6fcbead20558c68adb509c20fd3aea16e0e1a1ab0393e0afcdab35561b7ce710c81bd7206e20f7dcdc36adcbc534a919f829d35105b52ae0a0824d3b3487325b0b04455ffd971f4fb165d1a24f2c38b12d06b4fbd5dc13c6821d434b2dfe4ebfb0a083567d520963d8c235ff327205ff3afe13fafe74ac222022c0d724af679d7b8e3db60fa9499a3cf4400f78bd7de64390970b0cb68c4ab3cfe69e4ff}
\pessHexLine{05504b0304140000000800000021002a3284e5b71200000848000025000000757073747265616d2f504553532f4c6976655461626c655265736f75726365732e6c65616eed5cdd6e1cc975beefa7a820179c9686bd2229cb8e6c05914809364469090d1d021694414d77cd4c8b3dddbd5d3d1cd28b05726104f15d10c0f00bf80d72e1fbcd9be84972cea9dffe1b0e296e9c8bec42fce9a93a75fecf57a7aab9}
\pessHexLine{2a92752682a05ccfb23466e9aa2caa9a9dbd9e4ca2e3a2121f842cd6552c2ed2a45ecabe51272297e265b628aab45eae5ee7c979015f06475e2c8b4c1c17b2ee1bf126bd16c959259234e6b5787d2de2759d1679dfd0dfe615cf2f2f8a2ad93aec559ae39813111789a882e09f3e8aebb290e213d383a588696ef0cdfedf057fcf26e9ef8564c59cd54bc1785caf79c62a51f3341709abf92c834f799eb05254}
\pessHexLine{fb7595c2a732e7a55c16b50c82f3a59082cd8a759e4816c3b79ac16ab04a5ab338e3528258482e068e14191a242a364b6bc9d21c570de2229775b58eeba2926c2d61ddd98d62c7283962b01288b95a13472c13f35a7155a52ba1d90c7825985cc2d70404a90a2961e552d4298a2b23f61244cf4078a40f2b2b2141f41c66ade7f3f45ad11907c8da1c0dc3725ea75782254a99f05dc6555a229f635a9ee6f255}
\pessHexLine{99c158b40e033be26abcba8950394c96bc020d55e2b3d23a03150a9a8af26529a802359a8a2bfc4dc2c228449ac7d93a114914042fadba959a592a590ebf702400eeba621c9ed7ec54f07c4fb205af667c2140cd198a5a5411fb4d8d7378a0a6cf8b0a67024f395f01d74af1eb0aacbc014d838abe5b8bbc4ec96c600be319daf45951ff32c80b96142b50debe04e70151aa35cc549649d1aa750531163b3bae}
\pessHexLine{407b5914ec7f1304b82a282516ca5b4f41bde738d1841d3855518a9cc918be25ec55baf8163c8fa3cad5073a50c18bd27cf1725d032375d17a7c922ed0868d67af73b0217c6f3e7d555cf7907d95d62f932425db373e305caaa767e87cbfe672790a966b3d9aa0493dd2cda471c62bd003185ff67dfa2ebd468b6084eeb30fe856cad5c10b57e51afd57a60b08cffd4b71038e2ab28402986ba7f57c9081ca13}
\pessHexLine{31f71ebd51c3bf7fc99eb3f39b523cfa818d94e59e2b562690494472e26840762a29a65e860183ff46b0aa84d1ff4cfec5befce12fcaf451c26b1ea14784f0e9973ffc893d7fd1fe843d66389b7e0e02e3c16deea6e2bb9f9ec18e4ad42234f7053b648f3abc8338b31b584142ba651fdbf3c7acde14d3d53afba4ec76eed269cc4bb4279950257a08bb02430ef3071a115cdc255d4c246439a31f33dfc93cd5}
\pessHexLine{56ffbe54aafe817d7c2f7e27aa82959fd8a8ac8a05f8172a4cfd14b2ef2bf8ed77ef0ae0e107a5a46378702caa3a0552091b01798ad89295664e15eeacf9e30899868485deaaad60a57ebeb5d445c71de90c0bec58d900cc4524074c66168ab6dbaecfcba66ceaac45034d7dc28883080666201bc25755aa18241b819990f29eae1a55b19136d2f4fc0fbae439038db0e6a04594caa04cb3d2050ac87700c181}
\pessHexLine{8322a2b7e2259baf7324ce5efc237e539e1bc9f5ca454ea9a94d0797757ea1ac92a8d4f89c51ce1aa9af671926e4320cc1e2ce518cda5bb4477a51944053034f7941fc43553f15f902aa81fee4111ba13990968e9e6ac33e36298e9d1828ba92c58b22537d21ff09c8c8920c015557f806409fb13547d1e3e45e36052a2ac722cb86e2e61eba516326b528ada0fffd67f6018ca67f0d957147b3e21a4749ad98}
\pessHexLine{30fa7d5af6ab92ecef25478fef69a694fba0e61d3534e3d8d06bbde81ab59508bde9d69420d19875aa7484052ccd04d979cc8c4eb458dae4ef15e6ca8a0d441ad46b2fe424e658801b3c9704ea002c55fc465a28a610283d0c30a5a639944be47fcc048f970ae1f0dc61548dcb60150c303fe72ae437d5c24d2b17581b963f88f647b2c64a40b0f1397b032e905b930c01fe68b64e33c8d61bb4c1261cb21d73}
\pessHexLine{a4c308074426479a207e41eb3076044e3a18b410d007cdc0ddced7b4b5cab8cf79bdc036f03706fba509725cf214a1f58a5797aaa0b279c617dacc63008560bc1406034e1c07f85b2ecc1e00d1b302e5f334f7f730eae32b8d86cf978050018da633449522bb09789661fef03621ac5c7289ce56b0024a40c6cb315ba457e8261cc6ad56e07992cf0594862b9101c6b3498680bc4d949f959f34b23c2a766405}
\pessHexLine{8641a0cb0554c312fc177cf7736803efb1e70a1656e23e3242f55c802be32f5d02b7900fa383e60ac41129e9038e659f95d91f2bff8d409bea79774c9b55923e215eb70aa64911ee870f5a68903e9b2a7b4d3157a8d53d65f64c675ffef817d660d0b86dbca40787ec5fe0218ec29f5abcc130710d600d734f54161b5c16bf55e962091a868a028e9c260044f0e7753e2fb2a449e397ac5889050f9d18be2b4c}
\pessHexLine{d5decb97a1e1298ab1d133b0448b3350d63f84188b7da22d39e4c9658cbf3b93eb30836f5d13d839880d7f4acf02717482d9cdd78d445e96e93236857d2ee4f33165573d730a3849255f6540ffa3799a417e414520cc33a263e9dcd5533b4e055eeff1aa1dc1276665d8c2e36890c930a2da86c8b4394685a095e10a99e88f93cf4ed0022bd1416f64a09f83b4dacf7169dfcb5dd4ec663d15555ddf6db92daf}
\pessHexLine{c15983a6da7404045da519a151737906291db7c650e5b31bf671198fc187e11f24e6e5d5986485ba02ab5d61153121b8103925f964dae46c3461a70c4a9289c6d172023f3e61bf6213fa0555f29c4d6cb680a1a632b70861d1f1c93e62a750e68d3eb66efca30d3618898dd356447f76e6159a383a88e11ab8251eed784264dd8e04254634b114d9bc9f574ae3ce244de976601fa652deebea3e5ecfd2786a0a}
\pessHexLine{24ae77c1deb233a7f20beb9c177ac3b87c0b8fde5aed5de0289c70468f9e3d8567c8f50558e4d02225cc996f4d9654230f8e9efa638f5ada9d03493b4bad76404369989607228067312d3155c9590dc255461d565440c1de1fb50ddf7091e5999efd02fe29d208675d8170ded9440d5b9c53ebe9543f38bdcd5b9b84879dd5d3d8ee3eeb6b5627b69e9a67729aee0934bd62aafff7aaea0eebdb5aab2bcc5098}
\pessHexLine{b7e36568423bb64ef5f05021d5d7285ba61a99b681acd0268265dde1c5beeed8367625754abc96c39e0c10347fe33a76aaa5bdce619751a9362b24319922a6c191921abdd88168f41c1cd2a4aeb3e9e66d6c97011778dea7c5094d70889dfa8a1bf6e5dffe133b64dab5e46e7327b4bdd83480ad8ce2652145ee505e0fa173d05294c39600f4067e21848f417bc6c336f2bc82ed53a4b7951f483328a3590e41}
\pessHexLine{876df378e84b35e56d9f6cc32e1f484533ec37e9e0544f6a5e8a7e82e7f049845f7a85dbfe693f3321ae1eb2cbfbd94be70f69d1dff669d53ab76050898da282c621a7c902fb2f36d1f8de48e6a1bc728966dd802b3c0d5b4938b725eb5616a6ca5f1c03407c292da50c29ed28cd94f6c553598ab84d0fa4f2a089278ebff3ddc139a7e8878048b25edc92dbdd2f44b74a903c9305e36599a56ac7a99a8e4012}
\pessHexLine{3b5b6a1faf8f60805f3c1251cc558d6e85574b5a79e1ffddfea7707b45713b8cbcbd4a6bbef0830d7d80c468f33d5aa2dd2ee9a1b2281ed30e94f05b82f0e0e8e0c9cf0fbfaabc7b1bcde5a5aae77e15550bcba13a6a096cf648524807f785c87747095d24d74a4aad4a817aeba61a8b029ffdec6747cfeea1cbc3d074d5769ed58b2b63d4e200b0ecb4d58a5589b08c0ecbfdf6d6924bdc8cadd0c127e6747e}
\pessHexLine{4c47c33ccb023a464124332b8097f91a9851bf41ba0228b34f5d42c03d197e5d829664f3b48aeaf21457756dd3954d43896e76ae7482a1c0c1875ffefd5fd3b1de12242cb531d6882ef5b1daa6bda780fa953e9baaf92c058e6eceaa02f6d4229a15d76745b9cee8148025ee68d0e48e635e553778e3233a2d36fac4383110519ffa92025f15d713141611078806cc01bf13052bdf87519a27e2fa1ef3b26243}
\pessHexLine{416df26ca3f7db396ad33586fcb37f1554f86fb0e1fd3711230cbdd336b251b7713c2414d5cc4f6e1b31b43aba95a46380160f0781f37ef4fa0c82a97d7783eaacb9f381b686205951a798c7b1286b9ec7fa2249d39b35b9be9380073c83e9b9ba438dfbfe23a25b9afaa3deae3e1596766b1f660c2dddeee65b56dca9b16548a9ffa53aeed6a772fa904fb2325b4b4c2cee1c5c5f2b32b8a6df626eaba3375d}
\pessHexLine{6fee78e6ddd4b3dba96c39cf1c38067f7c0723f593e8b758b76d62646d754eb020948399b0a795a260097e558fe111ce2fb7b4520ec1277e010f7192f29023fddb63a67c86d0c493c36dcd95955ef551df52475eefd41665535a2f76ecac10ba28edd45611b45003d602228ab05e1929e96e18753dfdbefe856ba6a9993847a5b106ef74e6c9d95ae261509335735a40a343484c96a4f04cd1a087c21838052c}
\pessHexLine{eb1f81058799f058d31abb31f7e296999b4323c961570f9d430e70a266075837918ffabd46b1501a165a9a20c4a18d19122761df6e083bb8b8570219b1877bf4a9b739f600d1bf154ae88899bcb3f81ce0497d5362b456091b514d853264c3b9194c5e8b5b9d4b597c6e989a3884de94c50ca8bcf3122fbe7aae904674a24d5753edec6e10aacd06d867f2ce18480f06831b488468dd4864679a3d0ba08c5798}
\pessHexLine{d9ad5e7df0ad3f74005bcdad70546f6b6dd422175a7e5a4f4dfb35b49b07e7887b5d47dc5941870d6f5d568dc81c348a29a72631f6f0ec25cabe4f4de274698fae4c28f76fae3b1ebacb331e842063cd5ff38622dec3aa4815ba104d2d1250f844e74944654b425dd87cb8e9a93ca63b4b99ecc7bf36d0594bebb46d992e9c472955efb5720a10e96ce07a4db7dbd103b31e68b9033f696211bc6747f778d76a}
\pessHexLine{4ba4310999bf2cb29bbc58e1c556d011537b2fd81b6d3059e31e29808c2578b59fe6fb669fa4b64103cd174d9e7ce0e113d5dd92944e6bf74b54be203be02397be0e9f3cfdc55da3f3a98d0ff072750eb3db5c1bc66f9aa96730a2f58ee19d02103a6d891855d41bdbe64ad7636d8341f0639b919850ee8e2f9dfeb6d40887607892e8aaad0eb655300fe68fddf3031dd166c2662aae5315ae8b8be2dd974f1a}
\pessHexLine{fcc038934fdf38cc31a04aa3c04377d0e69fa05f3c743e50dcccd4396a532d537af3a0d710fe5e75777dcd7a0e0b6f75a7505dbae9d514c15e226be9b51dcf6ee42e7a3132faf472734b9b48254cd3247247558d5611bd8d0152d2a156cdab1a376d091a82556b77b912019f76d8de14770bf4329d9c5b8197b78bc35c11db5ce1dddcb7ed8234162eb5e95e819e78b275a21439fd3c34fb5a7ad3079b30a37e}
\pessHexLine{fa154f5227128b55e305beeb464a307c1ae63a27e48fdab3dd7d1dbc2f9ce16de113e2e3adb8615908dc0e9c9139a399fb493fade93c27692bd62607d735d2a9c14d826789854fc3a732fd4ab27787766b442948d4b3abb94b936a270708fc7e5bdf4880ec52bd89627d66a220192374e5e7e97e321ee617df4dd14036874fde87d43d23c464ae365a00a81bc2fab512f73e97f7ce10d4346e4b56402f098df5}
\pessHexLine{eb4bb8806aefd874b2875d377c570dd38c7ae989fc92bdc6dbb9ea1523c8383250ef64c1337ae188da75f82a1756777dc9d7be060596a953bcceab9a4708f8f005a83957f73deded6ff091897e93ca6d2537bb62b449e3e86bb015bd1b28eb00beaf3cb4a741f73fb9df1697cdbb9ac3b851bfddb37d97fbb8e7884af1feb8e7bacad05afa56061d9372d3718c6321e51c6a9f22e8fb20ddfcd6e7a915fe023e}
\pessHexLine{b459a60073682c0c19b36286671ee875df8e263ffed5218f1fff2b748ebfafb7008d6bbfdd5dc0a0af5d0e758cef9077ff86def67fed10f81e6e6f4e82cdd487390ea609f7dc7075ce800741e1d099f06d7bb93e77ecc479e547a3b79d7b7678f0f42bfa51f7ddd0b90ed6fbc8ee33fe379a58d4b984811d6cd4030575638a5e2fc03b280317d78773a67731eea1fb664e1bf6cada9db6c8a8767f97ac3c63af}
\pessHexLine{45a49dcdfd8373e54a26d47a8469a4be5b05c2bde5f2d2f143e0a1c98d5f3d1ea6e9e81dacb46e19ddb9f5a5091e7e7d4bfee2c8e3ca9bdfbacfbdbc68f64eef52c77bdbfdaacd4133776bfb5f1c3aa6b3bd9d3700ed1571965970fb018c5affd02c7fe45d64dfd679efb675705b6f41ada331005e3a976c3c222a6c3c1a3b419cfe6bcc44905e2bb7bba39edceed652bd83460a27427d4731e51ede59c32f46}
\pessHexLine{eeb1e57eac97fdd43c65c7ad82ee043461116273afb5aadf9c85e2baa0e376002d6221aa40bd9c27cc6bf9b8d95077df5662351355eb4f52c002a222f45f21b85fa5d94d037ee9cfa7eaa329d028aa1b3cc26ede3de19ddb27ba00bb1b2887f6060a3ce6f63156146eafa52c4bc09bf6bd6873f7e44db1ae5251e1dd9349c9413d30035b5f77bba352f385bda302b2bd21897e9ba7a0a11560a685b92262a87d}
\pessHexLine{c0be94fa1b174afab34caf0d528104c46b185df1acdd5f5600a1dd10a9c419bd4b5b9b3f99a0c99ee8bf7e81bc0eb3a00d71820c848dfb245b46bf6c8cc63e468a7d0c886b17f8f6152c90aa45f05ba4828c16fa07923e0dc3db19b8456350cc1656491e9068ecb461790ca79b57559a2c4494383d6938cf4e82af415303784c09f58ea7b9f9b314afe80fb1283254e5b4033e0981ce338bca1a6d14959f1be6}
\pessHexLine{6ffe099ca8155a1e932d8d6965792fa5f427682b44a84a8857f968c49251eaee743606b5358668fe0f86f3f1ef2f98e6860c029127837f67e47f00504b0304140000000800000021004f831892d8090000d322000023000000757073747265616d2f504553532f4c6f616465725769647468426f756e642e6c65616ecd5add6ee3c615bed7539cbb8ab657b124db28bc71d0b8dea4815277eb35502086428cc8}
\pessHexLine{91c805ff44522bdb6981a02882ed557f80a297e94580b64fd0fbf64dfc243d6766383314495976b140bd802d0ee79c393fdf9cf3cd68e3d45f45bcd7cb56b328f4208cb3342fe1f5ab376f06576cfd65ca7c9ebf61737e9d330fa7fde486df6669c1a7a0040aee95619af47a69c613283cfce3c379b8f845c67356a679d1eb252ce64586e252add4f9abd02f83f37495f84af4a7299fcf432fe449a9d7b3075f}
\pessHexLine{e7e9226731bd83cb55ccf3d033f3da4c2d78e9a619190731bbfd19677939e3ac2c607c287e7abd8f5ebc804fa158c590ce21cbb91716349b253eccc284e5772f8af09e43c6705d5ef2bc18c08b8f7a3e9f9b21f82686259cc2c3effef21be867700e57f2c981be8f9f3e0b717578f8eecf724cbc82d3b31e4006fbd07f78ff07080fc087d01944e9628463e7d58765f5e1aafa30823d54b68fc20027f819c5ff}
\pessHexLine{44e29ff3148dc180bc7ac7a2152397073985b6202342c741d921395c063ccd790ca4cf8dd324856f18ccb4f9017e62f0f0fb1f6046a632b9ae78961f4fcf607687cbcfee5c8f15bc808009913338c4d17fff0b0ac40fdc046c2a1f03f68e43400bcc50cddfe0506a003477c1841bfc967925f42f593988b82b160966ce20ce72e8cb5132b5e0d1dc8d5015730665ce125cd8d9f46615d18cbef6873cc0a73df4}
\pessHexLine{c5f8c1aa50ce4c4c2ba7a4b1c29f3d61ef0ff8f26bd4d19471b4502516d008d92bed20739457a5ab5d40177584ebaa878e239441979065cf6c53285fc3cdc3777f842c5dbbccf7a7c04a3448bca27c304893e80e6e8a205dd79624005aca308b6de1a9d235855511260ba9d9d6abb354ae53176da8261a90051bb9c2f854f0bc30c9ba3069da02e88b1610927003830a82149c6e752e5fca4863dcdc34e132fc}
\pessHexLine{58e0dc74ee26dcbde7399aef4c4530256ab52b5e8045c0c31a701e96853b237dd02fb01a5ceb0a10d0c7a170e99a1e0b7c2c30aa2747668caac7d2b88e63a7623555e3441d4d7c51298b416d4da0c548e6e4688890bd46701c6fa07944eb8fa954c8651d9c53ab2d271257874a7ed406ecbab030b29a2aa3b5a68cca3f73845e0123a12089a8888665a0cd19d7958db5b2f11665632d9e996856be62ced4fc87}
\pessHexLine{df7e0bc135ce5d25f334f277881fcef558e4095b5da1764c15b66fa2e1a80f63da20aa762dbc3459e4965023fa96e31a2c7eb8084bd1f32aa46488d94eac08f5122fca0fab130e84b2d7ba5f91a6dd3065ac00b9bcb01f7b61077c3c7a6ec3b92b4c4793d1c460a9e7fb347f638b5fd4d2b79b3732c5f55e2175ac4ca1d8d7609413eb79dfb20295c7e2e586e2127d47553570a15259e86441dbc0671e2e8292}
\pessHexLine{62d0c7793e2af7b9cee0b1a3150f8f9f825a2b438baa6a89c71e74c24a31a31674b10f812f25dbc4585fb1818f6159039c6d1f548629ec0d3bb127b0d4d836d5ae69408f451a7bb2e7602fe3fa6d6c5e4a9e8006fc5fa6be16ab9c17a1bfe25bf23fc78d891cdbee409995f35b4af09761810c8b78e77ffe2ac65b1a136dcdac898d87f7df828f7ce5fd7bb82d0e76828acf06c35a359240b00cc5496817bd3d}
\pessHexLine{c2d4df1698a76481deee553b1905c2c45f8973054d5dcb16f26b48c208ce3e510dded238156fb12e17642d4a8401ceb39a98c05220def655661deb7549af5186de8549892dff1e82fb978a9ca2dcbd164362713fad7897a41fa8942c8487efff717100ece1fb7f6aeaa5189265ea81488772d92593a71bbd7233b71bdb7af9e4f4aa7cda29eed8be68158e9a8c7c003ca0ecdf696c645709db5320179715424e}
\pessHexLine{46a23ef48d4d82a96e568c6d70b1f2bce37e6ccb9db0ad9e3c546ff3c2ff0d82c58f6478ef9f14dcfb666cef65682d1e07bb61ba633f58a168205774521c50bdd421372c353352d3ac5054a0fa188653829a232a79d6b1f5fac2cee0de190c6dfb322c92ba3bb4743f85baa5049a6c163e0e20e8f1efe83988508119894e61d3e0e316e6dad21e6cf33162946d1303bb02d6e8758d4b3ea7e4b4c056676eafab}
\pessHexLine{f0b06411f18db233db72aad9a82c337d5cd5d5df6884ac3aca76f5fd6c24d4ed76d4c8c451430ae66c8d92576cad768ea2fc38fc292daf5a8f5cfdc79ad89b7da2daf056053674288533752b93c95b813dcbf0fe58acb16f4e11a3da09023e7ef9897511d23c2c7d305a528e158ac7cf41f173a88dc97f4f1fa3e9f2ed3ae0583363246ce8d622e13eacd31c7f09a48498ae34ba4bd23844721726c0132ff571}
\pessHexLine{4e9864ab12e86aae10777588db9e17a405762f7d8937802f30dd84f5922525e9f27914cee84e92e3fe88529c2e6ef3ccc584be9574ad65edebbd9b4bfe15dd072ca7f59b3ed9205b6efbfaac36f6d5cf53df343d6b4190da7c753524ee27a9eb995bc6be28e8285bcd146df06b3cbe57f88d7809137ada2ea4665ed21b73f9a84645dd27285fea5b2173eb286465f227947b34918c9d2858fab2934c0e8c01d3}
\pessHexLine{cd33d664a84133693ddd994af214b597748a3154a6297ab94d7a83083d65e173143d7f9e2861e7ea79a2789621403d510a738bf96d972a1f099197e2aedce07f6a0c31bb0b55293778e0a4c603ad222c3900ae11f8ccee78a283c53c76d3f967c900ed0eac1e8820cee751d505c5a6cf57d4ffc4b3be87260f1ebb2a17d6d1b5fadbc7aed5df3af21e5ffee02e2f7839a0aa1c892a48df2af4e78201ad1278ab}
\pessHexLine{0b019e5f1ed3eb68ad585648dac57f2847f5992e24e9fcea6275516b52545649f80ead57822ab38fa6e5005a92af7498ce84f1936c8cead7004d76a312dc9ec566a8131a3c683a7306b1d5b3143191f3ea9484723ad50a930ede48f5cd5e46d413c475177554532dfe4877c164af24aec9cc2cb9b696b4994f89e06c5f15eb062dac556a661d3bd58669aeb8362b0a3a720a499ac72cc256e68b817ebdfa3aba}
\pessHexLine{271c8922bc27376fcd74d9416c4d72a4535575a68aabb3d4a46ae0b681827d4cd4667d0afbc0f0ec7c2b32e9a00e13d36b3ca2939e81b0a2719533c34d574c29f102a41ddc8440df79ef12f37d458edc0e72c6c82c16675158aefc8a5b9e1bb38e3acdaa28912ddbb188b7aefb5e91052b9347ed99ac876027685801daee7ace09b8f6dd146e9221128c8a584f9abbde9e7d20b21dafa2469fc17a869af13722}
\pessHexLine{a7522cd59e586a5500ad699b7a0a8f892fcdecc0084ade0c54fd2b3b79aaa8a6e11e30cc8411bfc3df7e15c43a673b191d1f6e4d85b2dad2d0852cea205f088a7bdafe2546137631123aabb5f79a4d608b06d1059a2da01e526115696f1c0ef1ecbebb950e9a280a68663baa5711ecff147eb942cebe8ac5a9eb15917eac3683b58afa061cece076cbb57884b5063932d5b82a5967e2afa2d490a3b0e15c6d90}
\pessHexLine{2219f9adec9e2d699d115b1026ab645f48630f175fca0a9d96aa8a173b1d1011a60b738c11da801daa32e955a5c1ad9d388412736cb38e2846a27d0fecd7cff84f8284fc0f0d8f26ddad5f8173c45efbff27f92f504b030414000000080000002100345ad03fdd080000481e000025000000757073747265616d2f504553532f4d61696e5265736f75726365426f756e64732e6c65616eed59c96e1cb919bed7}
\pessHexLine{5330c8215d1ea96d291a0f461805b1220f2204b21d776e86a7c0ae62771153552c93acd6120c3087603039650172cc2def907b1e454f92ef27595b2f92ec04b10f8161b78b45feebf76fac52654d21a2a86ee6854c992c6ba52d7bf57c369b9e57562c857e562c9596362fb7ed39139511dd8ed7bcfaf6f995481b2b551545bf7c23ae6a65c45b164e1a91fa378ff77f12fd94bdd472292b5eeccbaa6e2cd3c2}
\pessHexLine{a846a782096365c9ad306ca134b3b960d28b822d591348fcce2d8b770d2fa495d89b0b2d58aaaa54e88a55bc14199e1a1cd4061b3d99b22e4429b0963193e6825437532275cd32c52a6599ccf05a2eae1967b5962548af040393ca36259320c6893dbb84bad8d254d2eea7ca5830a49d512a75da483b65e715abb9b6326d0aaef71c7753f2a2d8ff16e289a2150d92a54593417cbc633cb55087554d29b44c23}
\pessHexLine{c3495ecd789511c34a18b36f04d769de4b62f6d81cb69316149c0f04783e0e62c05e0bd888348e2436c001100a96650afe583a02d368ff711491bd4ccd617ce7d60b2eabd7c11da790343351a46a51c16af8c9d8a95cbeac4902a58d7fe18ecd2c9f4bb8e3fa6b9c94907cbcfa4aab852cc4daea4b9d41db6ab9b6fcba75f556066712d25a1862bc7caa7995e6a74db61401a0bf71e69e590d628d06d0573013}
\pessHexLine{9f438adf97ec98ddfee16fdf111cf719e1490540b239fed5d7ac10d5d2e686a985734f86b796cd9d3da60c66cbc4c22f9e92fd2719087e0da895ecf687bf12e9d87360c727ecf6c7bf30b9477b643c35f24678aecf08b12b829c22be6a1c119eff5e0009d988c4b814729993bf010bc7bd17c61d6b85e1778853b2cf069267789ab412f256c218ab075104e82a2dca7e7b5288e47e4643eab77ffcc7403477e0}
\pessHexLine{84cdaf2386005aa822eb5f62499562c97bb6b5aa1142641fe25babcbe43e8bcfd5d5abee50e07ec8be1949b4c67fed48bb111b525ea4f861649f3f917dc8818e647826cabd5741d8ed66249611765a6b9539c1f1cb268ba6629225ece4176cf282db6961133a9518512c58124f0b11bbe3d881bf107248857417efdc8f41324ae88f47d1732088cd05b2a5f099a68d872e95fa0cb4924612f433b1925e556485}
\pessHexLine{b928d425b3973215511700bdd56122c467208bac64bb640ca14a6984035febadc02181628e623220b41d29939c9c78fbe3f7ce96645832a63779cebb574fd8578c9089c51a79d0bb7956f3cac10940c5fb352f020b8e4ca735367e051e8f3610d2a221e748f6794acfad22294772a7931013e238e6dd4e4b3b3b6326300ffe5b242e43b089a2c426b2333a1e778fcfdca3d7cfc3016000238bd40544cf518944}
\pessHexLine{8a2ae42de34f51e4674efd984ea639af9602b9e34e16ce9609e31672e290be646f9033ab0479bb6cac93786f185da3f5db1ffe0c43bced4e87a0a41ce30bd8ab8fead790c6221766f6ba16d3946b586b90f27f85cae1b23ed5b873974ed7cd154af19a77e3e98a175393f31ac1d8017b5debc455f38f86e90d27ac298193074f81f421f6c728a7c74908e5c4934b52a5355ab44d8b1ce2cf41001141e3aee8f0}
\pessHexLine{a0c16671857e262991b9dcb6fc0e63225db4a9273148b9e25336eccfef4f21f4b80331bb72c96a9875b6a5cfcd836b95d2333c1326d5b2f621fdf193ef7879b275b0986e48be8940cd3379c5dae27aaf975c6ef0ad2c0d385ca3f7a47e72a68a95d0d3816192befdcbaec12465cb8628b8069d3a3faa7c8fd2369b88ec51e0ee6a27657a91b9f902e913adaadfbfd93fda617b396c24f7dcd881d75233241ef0}
\pessHexLine{1e15d410994ea6c4cbf43f77a52732f369974ed27f0f1c8f59eb67d7cda8e5617071b0fa296887396b6a730c7839755b93fbdc1713ddcfbc1ac1e3e366f58b2ede0a34fa17dbc26d67a061374eec0ee30724a75da45fd0f9bb1ad6acdb8af520876f2047ea7d1e77faf99c4b547896bd750b95d2658219d13f1404354451dfbe085980f4fd6eb86033e7c38b01335ed7c5359b108d33b9729dfe62413f6553b8}
\pessHexLine{e6c4e51c90271ccde2785ad67a438ed09fbc0f242e061e5ff73528ceafa986d0907ff360d54ed8139cfcd73f99c1d8cf5405bddee4377b9d58c98dd0ca5bd42752b7d9dbb070d5b1db59a07add385d017eb2cdd4756b6e1dae890744ba64126679ccdf98d5f76bd455e47660ac1d8d697a4b558999dbb6c3fde07e215c0f44ca5f5c848c3377e3ed943d7737047ea770f72d304da536ef29fac9d0539851093a}
\pessHexLine{efde7e72a9a4efeb28aecfc80b1f583140422e583ea3689f6d087216ea096c5b39911c97df7af3bdf0d72f436475060d570bedf9335412e3ef88666046fca8f1298c00f81c144053e3f03e009309b55874135977b7158032ba1deaaf9eda6baa69748e787028069668eea20b1f31ae2b6122f3c35e9a2b4363a19378cfe10dcb51e17469b1e421a8a54193bc5976d6e0d20e369f166826f93b6f63e7e96fd891}
\pessHexLine{7bb19d461eb43e1e35c68f4222fcf5664168cbdb647bfcacb71d0e0424e6dfe341ed3a3af8f2e997879f1f1d81fe64a39079a5f0e6b5a0b9e39d4685df90e2b10b8f41cdfb0f63e3fdcb26cadac6dd4a1b0627435a3b1ad05d749160fbb3a33e679b71bb63feb2854d2e06e6f623cf6434f3f8977d815b1b4a260febd2e966a667ed7a805e660d616529dae8d8c27eb2d16684f50e2c9d1e1e6d28b421b1487b}
\pessHexLine{1dbbe775c151e82e7d15666d598ee3f5931db5f5592c84cc56d22148626fe44e6dadd0a71eb3014a7be33b787a0f3c39782f2c774625673e193a73e6f70cd471db077d46b8bcdb1a9a789d75851f0fa646e2433363fcd5bd4fd45dbd97b60ba7071781e0efbb4b816fdf2878fc582ced4067409f92d664f2419dd2717fa53bca366c678ef1f65cf736180f64a23e8fee879ba2edfabc98defdbd5f934a559558}
\pessHexLine{b2641d731b7edc214d3c743e45d4cfc67c13b5083cb0b0b05e3262d5b6bf1b8c0e9f1e1e1c1dc5e376b46dfc244a60e0f376a32d24fb9331062de100755d4b677829a8c6aefa4f4b7d393796d367a5c6d0659dabbf8abeded8be3c47612a1cdeed3fa0e8baedff2fbdff85d23bfe04f181c5374c487735485b45eb4cd5a6573f438cae8c767c6201bd3e0bbb84b12bc00751b753d9ad59c0a5204c98c4987e34}
\pessHexLine{7d6282505f90f796a9aa963a8a0474dbf579f0df504b03041400000008000000210091ff7928480500002a0d00001d000000757073747265616d2f504553532f4d6978656452616469782e6c65616e9556c16edb4610bdf32b26e821122033418fa9dd36491dc040921a71811e0c835e912b711572492d973285a2408114817b6a51a0e75c7268bfa0f77e8abea46f76298994a5b40604485aceccbe7df3e671}
\pessHexLine{f322a9331904653dce544c2a2f0b63e9fcf4e2227c23f4dbef954e8a9b9da7af844d33350e9f66533936227ca6a6df96d2085b982a7ca1f481f00b69bf4b656196e1736112a54516be16967f07c1d797b2298b4a5e519b5bc9d8aa4207c1a3a307c16774da88d852ae1a991c1991a886004c364a4f83004509d9c85296b4b0b511d991aef3b1346470069a1426af3341aa228bd84ae492725192a8f0e5b03dac}
\pessHexLine{82eb89d2e70ae84fe7b55a5c8774a6a914c6aa18a986501ae982c66ae69151a16d41d7978f47af87d75fa0301ee79eccb8d01a41bc9bb03461e408e5ad95b672cab0e4441aa963e901d6954cf0cc85e442d7556c5469c3e0e8511014a5d454c5f84aa84b7410689ca32a058ab876bd6272de30376d925b05bd66f9bc30f24e4f8385304a8c33493fe4f484563ffff123b37d44cce7b8a8c16f42899ae2e4553d}
\pessHexLine{b6cb523203385b654d0d0a16325b9264b24426b53ba2a04462e7047f83d2800c9cbc9810985556b6b5b85015128e96c8895f738cd320010af04f39addeffce788658f886039e150d25b4fae51d0d56b73f911ab93824a8e1906e52501910f67f516b8230e8c909ad3efcd98400c6b14d082ca0cd2e49ad3efc8550a5173ed6474ef05bd1c9973440f690d346b4b3a6aa97d6e76672622314a088b3cd24c39a51}
\pessHexLine{d3746771c324ba5f03876c645c5b47f7bc2eac0245474243cc32172c65d313f786d6586ea862a5dc8329c7d0eaf6576680890230201d74084f86a145d18a7aca0f02cb432a732aa152d544eb46eedb75a0d66ba88ff2e4b79cb5abca7399d000ffc25854f6e5291655156536041333b4efc4a511f9bcd5ed2d6756d286b5568b70a2320b6e06dc8e19b76346c7380cd79c31d5e325d24559428a6d1ac38d30a5}
\pessHexLine{eb9c88b30e6d8fe47ffee6a9340542d399c352c1b730dd2879d9d6cc651e792423ea2c31c211611a6484565eb964e98c6ae604b35b9dde528a8f9c772219996cc02e066b6a9e9aa9c73ddf700df473a671c889fb01a76221f19b7b3173a23ff6cc3341833b470871ba74360c3f77b9dc632d790af099f97ea114b47ee7a8148de8abc84fc12e7c3f0777a16d46818d87c4d44859f954d07ba36cbae3790f2b98}
\pessHexLine{4dcea6d1ba8582c75199b1cb015bedc761add0cd4844721ee5deffb0cd5ea536bd11d9c875b01dab849aa1a70d291fa14cda964cbc5938b9c5a9d05389d4dedcf4470ba5766a45ec133774d94b8a9c74afda47781b3a9546a080d76a3d29b2a483e246b2d1c8e40214b9d57326667702901d3935b55df12d5194aadd7df0561ced8c39efeb06e0727b9c1121102573a0da70bf4115697edd4defc3fa6338d4c7}
\pessHexLine{03ec32c0d5fbdf0ef496e179e59d691b6abe3ee01c2d82681fbacc466551e21dee5edaf700d98777dc3553ffba1cde177384fb41c4c4d3aeea9c5bec01afb4bb6d60bcf77abec3893799bb908467dbe00ef62d4aaf838696946e24d3050218eb0a5d49f17c076b938981e2d333d37fbaec3d5d23f11213adc91e600db7225cef1cd61df6d2d87bcae9429ae5fac6e76f5263991537ce533a4d4f71d12bb43310}
\pessHexLine{b5bed22c70d0c2f4dc04d7c9ca566c757338ba39e824a66dbf379094ff1ae8a3f7ae0dfc2beddd03ea8b6bb423ab9375b90e3b99b47e1efacda99679ce3e8d77506abc0b6fcdbb616bdeda338cb875a983db797bfe4fe1aedda0b9eafa3b24e4fbe855b24fb0c966837439a2ffbdc9a61b49cb195a6e924fc8df9b19877447f884bad3da19d37578eb903d8ad7de1704b8c3deb954ff0b504b03041400000008}
\pessHexLine{0000002100e2a6a78fa6050000af11000022000000757073747265616d2f504553532f4d69786564526164697843617272792e6c65616ebd58cdaedb4414defb29ceae092469cbf2d220da4bbb01ca55b3605145d6c43e8927d833be633bd72e42420255ed0e90589745254062cfbe8f9227e1cc8cc77f496edb8bd44d12cf9cfff9ce77c6496458c4e87969b18a79003c49a5cae1e2e16231fb1295c0f85c8a}
\pessHexLine{2c57459073293ceff3a758a632c325d40a19d63b32450159405f213ce09b6f52542c972af33cc112cc5216a035fb352f317cc2425e9e33a5aa5ad36c998573a90e24bb012d4c3485135ae46cc5639e578f64a138aac1ea85926bae13dc31c5d92a46f83e8133d8fffcfb0f9e17e21ab808142628f273295598c1a8a4ed475c4002fbe7bf69c1318cb66e8d7e47ed6f6307cee61e005f4304f7600b7944d9dc01}
\pessHexLine{8c33b48b73b758d2c3c770d76ed183e7d132259bb431f83b16f31046e1911822bdb87ff123441332b27ff91a4288c6e41a6ccc5ff00dcf1fc812c261c0faa19c91698a4407708f34b714bdd1ad2d0ecbe0e423234d39cf6155e93c45ae24c50e5088b58cc3a1226d642915dee7eb0cae781e4114e710e1256dbcf917b064410e71eecbb55f7f228c56158418f0106d9a262b12ce8a5546ba9fd65ad1b66ba39c}
\pessHexLine{a58a90a3f24a57b277921faa7e1d150b82fdabbf4ed4717270c6e43c24145085b7fb577f1fc38262e2bb0f938ad58c1256b6762d9ab54f2baf81ac813085bb0e3aa6d39e5094df7211caab5962fb95a22608b7a7d1c9740c73a379bd6e694273888bd80e09402c885c702ea1496d6b94c69a5d0c4ca942afc7f051c7ff01a06b9969ad7d42df655dafb8b847fd9e6e54b74ed074f79d9ef93e378c4675192d7d}
\pessHexLine{8c3b3e0fe270c65c2dbafd07b4e4072cc3ccb4d899f56136a8496cd5049af5fdcb3f74807310681b4f6bd4f16544f9f07450ad891698687dfad0b088ec4252c47e209364e9dcb421e0a57135af43e83670538913be1eb37c4656729f85a1f5413f961d33d7858897cb16243a869ba072fa4ea89c77500910444c6c88bcf62f7ed5fd722310b69eaf35d3c7e2580762d4d4153cdd3fff45774386f92c2b129f4a}
\pessHexLine{ee879c26365fd90aeae2f95ad0b4d0b2d17b9b0e4811573d319ea38f97b726ce5d82895f08be236ea31d9aca68b5ed59a4ba54a9c2352f7dfa448522409fee01c2967e3bf46465174532e9e643c33b47b50446384a8d8a4c70c33cf76d989fed188fcd703f4a97434a3cab1dc0c8cd71ddddb5539dd1cc7a85d1ba101ad39f351ce83893d8b661ecc6bb2fa4c024a589f4ff593bd22b233d021e5e167ca7f137}
\pessHexLine{3631d80856b2bc906911337df93239593b6d258cc263179083adee574914c2a8599ab66171dc4676c0f627c8a72618527cf3cf61793a4a8d1aab1feb698e7a5c463d34d9b2cf9254e9bd01cccc5062342bf5b81ce0ac7719e882c4caa813b59ceb3a2e2c245de375c9d66a3fd32b8d36b580dfa3851e191cf3e22608bc7b8b1bb83f1bf42f1dd3b2b361835be9d48e66d19f5b70adf71323a97b8896846b4fc3}
\pessHexLine{49e088285a75233407ed2732d433a25eb5511b1a20ebeb228e8fb143dbdeb7a75378b8435541cab802b906c22fbd7414392743f62a658e63aacc8b82ae3f4d239611ab206c50145ca017e8170bd22412e682e53883fb84f9585e519387baed325048609bd088a6f8cd527b13a359c344e8457c13b5f28c5e400a61cf3d9cc1f476c3079d007debf8067450f509a1bea195d510c99543f209ae68aff93f417313}
\pessHexLine{9c1cde0149e0cf7614bdfd06d88a577500a7665dff1ef75eb4d6016083b0b25ab6e03aa805cfbed2179b98c8dd781e1262c2c5adce62cbd8f575202ac74da85b621e8a5697e605f4ec68cb8e9dc8a0af057df05bcd63b76c13ce31b2b39ec6b34f1afd77bd881f527373b1bb393d5bcd186dea04cb68982eed51b6c793b996b9c7b50bc7ceefc3e11af9551766dd1b5c271f96a6749b6818dae762abffa22013}
\pessHexLine{6103a4c13b56d790aefd0434d28e33be7be7b846a2c5a8e64ccf4195ea42af81d17652fb209ad8a8fb6a038b62955729da33aacccb208af0f89f25ff01504b0304140000000800000021003d24842e49070000bd19000025000000757073747265616d2f504553532f4d6f64756c6172426f785363686564756c652e6c65616ecd59cd6edb4610bef329e648a516fd93a229dcb8681cc540d15449ac9e6218c2}
\pessHexLine{8a5c899b925c6a49da928b0241510409904351a0e829480f01da02bdf79ebe899ea433bb4b5232255b0ed23a880189dcd9d9996fbef9592596411171c7498b41247c10712a550e0feff57ade5d19a7cccff7e5a49746225f26f235ed66ca4af6fc901b6d5f1cf1492a337e0c7653c6fd5cc8c4711216f30c85f982023aa3da2c539e40e6e34700fb62f420e58ae5526566c198c6949ade95ca6af98aab84471d}
\pessHexLine{193361057a391b08347afa50c9a188f8728f6a851d9e647c5fcc3fdd894652893c8cefb353c739614ab0012afa2e8631ecc2ecc75fbe87a32e7fcc9584f1b1e36cb6db706f82da4124391f7105be0c443282a154301009535388a4fcb648410e81813ff50918c5331114dc83f6a613f0216de2e09ee1098f111b18b7f4596f60770fcebc1316394e1e72743cd6927d913c21644f388a1d148906d9fbb27ae91a}
\pessHexLine{7563da3e6eb5e8633075804c44b3273085109f589a46537d1e9d50ebc4253f64c908354c68c598d2823d70a7f3cf2cd76a3879df8f65d0f75946af34261673c86216456d3ef1799641c6620c0082231360f8e7e705aa3be56214e618f5408c440e0339f1e09b904346c1da7052a67281620127afd40622805a78ce21e2c31c90126cba81ea0238c3a0b41529031e0f78a0e3c0902db4a3c0139c902bfe192432}
\pessHexLine{e120328a061ac7553b2b100a8116305fdb2915f323131c9435bb350b2854da232407b801a18fe48961f6ec67a2460b5cb6f0ce061351027043929f3d7ffa6403b661f6e20d04f00477f40cadf05b485fcd524f3f76f1b907b709928732c58ca1384360f5757894b372f32e68931ea45ac4ed109448783ce39f5fa17ed264c0ed881ff8c40b3f9498b02886d6f520a4bfae5ddf852e0215a7f914dc438d6a00be}
\pessHexLine{2792804ff03392a73d71c635b966afff20ec4ba17089dcecf59fa8f682eae1d5b8eac0a31ed65483dfb0c008a2a941c1309d98f0658251ca96da68f012891f1501bf2f4f970919ab4f31f345a2f16a8106b8cebcd2c03ed1856ae10745007732c5af2be36e2d100926b0203bdefe455b3c3aed37c02f3b68d9ef80ab0547e06945e7fadefcab1d7a451432daaa8851a8e6f863806b7926b1514ec61cb75305d9}
\pessHexLine{aa6ad135315057abb5785887f9ca7c3c57a3d7a3e765f6b7aece60a358d7c23e4fb469cb75cfb9b15445ed403f41d4d2e571307c441e96345b9a3ba6c47e58b913526f1faf140e0f70f99eee6176b0f06c4773cddb035928c1951717512e902d3e8e207a2b6e1e1609b6dc85d4dcfbbcce2a9b5264b7499b32bb76b475af5ab00937f57205dd257977dd2966e68a3553ac74e93f4eb1050a5703c47bef15006f}
\pessHexLine{ff860c476586230e8270d49853bdc0d200a725151c4391d190128ecd56539dc203470f857988636228a300dc2e544cc7507461f6f2f9e6ece50be8d5295649f711ae851d6e48b9b085f4ee9689420fbd96fd529fa33759f6840c710d892026a9e04653d0f5b9883ae2a41f61308643fac014407ab5bc38457ef5d53042558329628eb327b235a934d3b0bba8b06a0f800d634468aa53380acf36a0cb72caad3e}
\pessHexLine{11f0b81c3c8dd012ff330ad12200733e57a581bcea96e9d6748f9677f06db781c89eb62740b7c926f432e3d1900efc08b7b561bb8561a9666852ecceaf6d92119572eb64e92052333eaeda54e821660906b384a465866b9a8e8d44aa44ac53a32d72ba2f51d5f265815711a56f2039cdd1f323f80015fa6175efa876ed17c188af186996d65e9327ef507fcd8e0f760c6d207248aa571f6c70984bd586bf3d1b}
\pessHexLine{b53be6bae3db9b91be5164fae2622f421967ca0ff152926630a2aa46d18b8d99908d0bbccab49594b983ac08b81c0e291348a666015d6810b5131e6d00d5275386f0ae851773dd96f0323a62fa7e8bb7d0211e2c9526439945e7dcef0f904cc1ff430b5b79cfe1bf4089b225a23adb5eb76f6e6fdda24c722985d0b99dcb828199b8539a77c36a0138e42cf2b2318d7be737d57db877edbd95d4dad1650f2ef4}
\pessHexLine{b3aa5765ed6f78b550698d6c2f456177abf4f876d90ece5ff25d3cf6d41454a86b53a9a593da239b96eaded4c77f6896dbdca911bd427696f4bc2447ad2168587592f99940b7b010e397e8a6912d86b1e5edd43e2dba615a4c13f539a7488317f1fa449a315d4ca27c9a728fbaffc5aca8980e1feb16b20e2b4d33993dfb09a8995087625926fd63bd64e6321c84f402b6ebd90f4f29e4d4ab9596a81bb3cd60}
\pessHexLine{d47f03d636f9b6b17485a14b8964e2a00f4f22fab50c2b538558a011ab27f55775dfbc46388c3d952157f2b6b3c2d3473a6148e7057e599d761836370cbb3dd3fc3725acafab58f8a8a66e73d5e46f9de8d5ed63f1803a310fd7d3b13655561cd351a8ad2ec58b505fb544cf010d47d566bcc026091f19dd1bd0787fa1eee31a90454bd7ceebf9def5fe9d5adf8c77f1bcfc55f87d8e4fd048ef7e857156c4b4}
\pessHexLine{9905010dd9f8a10982d0571274d940093b86d3871c5a77fafad761d2617fac6ab2f5e6cead4f3e5d181d8c3173034283a71683be56b064f86868583bc4ce7c617038b6b555ff55f22f504b0304140000000800000021000c13b35a25090000e61c000029000000757073747265616d2f504553532f4d6f64756c6172436f6d706163745363686564756c652e6c65616ecd595b6fdcc6157edf5f71deb2ebc8b4}
\pessHexLine{ad206d21d741434b020ca84e2aa58010614bcc92b3cb89c921c52175491ca00f4590f6a92850f429485104680bf4bdefe93fd12fe977668697bd68230b75111896c8993967cef9ce9dca8ba4c9e4685436b34cc5a4f2b2a86afaf8e0e424f8552374dde4cf8bbc14717d22f23293d59683bfd66a5e54f949915de0dce81767f2aa2c8c9c92273132ae55a147232d7269c0533af25fb208a26aef8953e9442a4a}
\pessHexLine{a9c9c4f89550a8161f95b212755119b76149f7a5363254c3b70fb34551a93acd8fc4a55bfeb82a6662a632656a153f2f745d15d916c17bee5ea27d65e516d5f5365c4617a252629649fae29cf6e8e6777ffe92ce5eca4f6555d0f994be38a5233ac6c627d7a57cf0e588e8ec50e91a2f743aa5b37d19ab84a90fceed7bbb778ce797859679595fdb97e1c1e3e9e0d6f13e989f9499aac95d35fe14c0d2f96442}
\pessHexLine{e3b8482476dd02dd7cf52788f7dd0432108d53bf79d868ab66f0427fc686ba90c43ba0cee4bc7ea1cba63638760414e9a8a765e56ba6bff9fab794ed508687afa927998c468f1e3ea44f524900ab1119995c64d94379154b6328b91609bb8637fa0e5dc274a47422618544ea9a2a69246e163a19a93c978912b8ced445592abd2031af6545822e4406586a784a5c64b0342b622f8d9d95a8b620294373752593}
\pessHexLine{801e3e1ae942f36ee3b6123927636d99b42ed8aa0b5b5ad0d8a3c61f958c128d4fe93f7fa1d30923f19acea6f4ec039a0b95e18c5d09696f8f668697eb546a4b5ac9babab64ffea20feb9a2dcb4bfb16ed0170144ee8fd27bb0e69ea483ad9660c2d581795cc57058f4c53daf01ccfcc4009d8f2ea1aef5e746f43a52d7858fffe5f7c20784237bfff2be16117b6fc3bed07d86f24d99d67c3d75df8d6de68a3}
\pessHexLine{74ebea40dee052aa450aa94c91338309d83da6bd6734bb061718bdb11ec8b02da446b467ea7336328466b7b0b86a9531a6d53cb3af71a1811453a814eb1e2c79654dee70efc088f06f3c6f340d40605e6fa6b2bf82bc39a3921db4ba9066f99e350b77db3f6469625520626b98dbadccfed65432c2632ef3190261cddea14b45784af931b4d10953dccb6e081809a0be1b0d0178537f5e62b6d1f6abb636a835}
\pessHexLine{246a4ac3dee4cf574d5ec5c24863550f0046c4a702d0416d9b52900a5e535afbd3dfff9b4c33034acf9fae38cb00d3b9aa8cb5664fe4ce8e371c46712b74c2a727415d0988388678698d20553ace1a60e1326d9f3395de12bfb14d8fe37d99d5c2dbb0cdb999141a4b63785e292aa4bc35ac27419705e1be8c744b7c7e0aca73fa39f90213c4a24afa5c7088dd039b995134e72a9381cfd363b77a5834959255}
\pessHexLine{903759ad506b6285b2e4c363c2ae4156e0cebd76ade8df4ce811bd67b73bc57ed8f1c68b0627fb0396f1a4739962560b14fe9b6fff11ee500a93e3273f1df28ff0f0e6db7ff2d1251e512a0c1ca3aa50df22138b96ab93f5de7a7bf05e245264be1bf0e411fa9fa89847a55ac842a7055fe873092c3181b0204d054a6d6a90e8321b109b328703cd6394ae22d5bb94778e90d9b3eb030d06a3bb051ec39e73bb}
\pessHexLine{59ee15d29d4d88445966d7e432637d594475aaaac4d8adea92cefc3d3b0867cb16aae5115783a90d7007823dadd19045bac9ed4ba6d07db9ace0f4e0c01b60b52523ded1af1832508cee2426a378f387bf8d0682d926e784d33b1a1544b629a54b2abef140ab81e686f30672888c1bd88a3757da9fdbda12ee98ac515827aed447b61f81072d2508ded8d4a20029c89a8b3a4eef9a35fa1ccc699a93f0fde2d5}
\pessHexLine{f2b0e53eab984d09eb38f7e235af4f56054f76a87b465bb19a3487a9d283d1f7389fa3c53eb635658f8e27eb20f9dcd62efb46753f90daf26e85e06e648c8d8e5d1bd82967db5ed1e025e6957215fab7d759b5c65f47dc09ee80dede5bb9e298c6772f1bab0ee06ba0adc585468c9fb58221ddc6d3a5c6ebb66e745d8368a9d159f615cfd205fc05ab8292252b2db2a81333cad4bcbe3d31f69ee1a0f23e0083}
\pessHexLine{b2cb595f03d176d5765a9fdd211757018b1828fdd9c179abb6e1b12b5273d3f61a7dc760c5df7bb31ed399cd0a24bc44375ffd116ca7d4708a041c5dafe8103f149941cdca543e703be45e33e925e196f94ebd481f60be286ccf3a3fbacee26e01f3a3898dbbd6768739e4b4b5fd7035b3b6057393f7b6b74c5d9d3a1028046dcd49da22075735c40a39112b5bc950eef2025d306a79374a437d0d6623234505}
\pessHexLine{2686076d0cd671d1707c42cf1294c6d6373ff2cf95563cb5b7b581390369592b0e2863cb1e173a1caa042f854db290f55a75e341dcd6b2f1c66213e4a274135ed85a05ed093da0b1ff64e35cedc016608e642dea0653e68bf6dae7a00fe95d629a13ab5d7fd669cb278e279349808e60342a72550f3ff26cfda4b3fce5661871cb4daa6b5ca219e04c5a0406631c7fe6798c30ebea2b2dcd761b9b1b4711dabc}
\pessHexLine{13da68610d3db86bfdf42b380efe235ff826ba1baa80af9ba9ba46ecd53b60fecab27c29ea202b16bb9eefbbf4c4e7319702076c301e2da465f4ea29c18317a2e3c7ede92efdc6b3e4a7f13a5f1bbbbc5c1697dceaf1afca553f5c9730cec81990ad639b09537bce1bf96d86c43583cc9de3c7c5b16e5b3ed8dd33c2ec97cd2107a5fb8196eff03917ebc012f26006809b5f209f01d7d20f875622c0fb3ff3a1}
\pessHexLine{95d059769f5b9ca7cda56b6177cc10a095eaa9bf990c06fff7767ffa939f7158ad41b9db5ef5a0ff4c728cb12830e75cfffda97e65bc542c8e07e39db79bb493eec660c7de026678469ba4e80a289d2d114f7b4f2b70b56f076f0d9d9df653c7dbc9232d5a3db40370ef871b7f4ba9e149a18bd2615c4365c3a3b2b8da381c2fe59d36edc0633c1f875acc741b3f807bc5a2ce99a2d98a37850cba1930e36f55}
\pessHexLine{bd4e7d625ad5bcd7ada50c2b768b70e09aabe1eb4230ca8b248a39f859ed6516c68ae5ae8a1caa262d309a3c1eb20d692984274b3cf6efc6c389b591cf209d745a47682bb45c50b8436b6b9695cb44656352a71bcfa4b19f48072cf1d6e8799125abc9c14fb91c374c1ff15f4678c4ddf1295a949ce9fb50e10676dc6ead1458aec56f37381c9083efae1bbf0b71411e7e9bdc963220ebfda26c18662ec55b54}
\pessHexLine{f8eb806de5725b805c00a25513edc7459f6c786942af3f70352092e7f6386729d62e4eb92cde0af4ff13e6ed10db0fa2b1c8dce014d9a5b788b79fa62264fac8c7367b2fd786e953aa300f8d4612296bdbdf12ff0b504b0304140000000800000021008097f54eea0a00009e2c000027000000757073747265616d2f504553532f4d6f64756c617250726f64756374536f6c7665722e6c65616edd5acd8edcc6}
\pessHexLine{11becf53f4913428cadadc84ac134bb30b08b62505a3c0828505c1e134871df16f9be4ee70159f620bf12d0862e4143807014980dc7377de649f2455d54db23943726677233988246866d8d5d5d5f5fb5537936c55c57c36cbab652c0226923c93257b7eb258b88f33c93f8dd7991465947cee5f0ed1cc795a74448feb000886e8bec0657cf928db2c8288d3920354bfaafcb4ac92a755c2a5084ce2d92f5ff1}
\pessHexLine{4d9e15fc8ce979050f4a91a5b35996f39415017cacd823b17e9673e997992c66b3d44f7891fb01efc9f05cc267502eb2f8824b3d5dedd797b2c64d77dbd7b4276990ad44ba36f6fc48a4431a4035751c3bc564b0cb42a0c0bd9dfe3a1561269346960b5f0a7f1973f6e69c3d64d7df7cff357bf5947fc565c6cecf8cd19730faa2cef947307e2ad212beb29767ecd59c0762852427e7f8fb4d08742fd9f5db3f}
\pessHexLine{02af775fcf662b1eb24469e1335e33ab376e336b83bf6df8ef2bd01503198e59c836a0a344943bdc453abb7fef1e7b1171769a555270c97299850204e49b80170513057cf38332ae59095499041dfab266a14845c9ef257eae295d76effe0c4840e349c3c4d34cac752ba4920ae49b31f8437a3c21a2e76a8adb4c3186b4686e52c5a5c8c1714459b3b5cd8e5999957eac88d81ab7baac81afbc64af8c11474b}
\pessHexLine{e8f173afa8122f144b2eb56867405ea56116af2664d9230ab028ea24810f3fcf414f60cd82972e2e55544bf8caacf611fef4aa545c30cf86096077f08b2be6b1e80a7e46fe0567a0e5870d0fa4744194120c638555cac8baecf813d8ed06f67f854ab8fefdb7edd6b764801df3242f6b4f84a1075eeac7b19766e5173c71935c12bd1261c3a20dfd24638334adcc094f3c91f86b8e33d8f50f7fdf38cc18527b}
\pessHexLine{717ae44a60a007a6b67b74fdc33f70af05640996a520dcab88b73c025fae948c0e7bea97ee15040aaaed6cdc635b27cb7288028a476b0e7a99f3229022a7072f59883140965b94fe52c460a8c6accb6cf3bc9b3b77a5bf12a84d1d8624137030dde9faed1f14b3cfb84c793ccf125fa4ee4aac450929cec319e84a4a7b96c9c80bb2742d61158e0988db2ef98ade5c9b18cc7d5df871c5816551b2374993432c}
\pessHexLine{5f79054bb662dd7cf67d2fae306181389882c1534b97f82a3712e842c052b479c2b6c9a1ac4b2ed651c9578b2a613eb95b1bb15a1d861dc79771585a408c60c8c187c30cb60e7b92a2dd8b12a3d12179db2744dcfe4afdf2317c3a0c59055992b45e31913187955a24e8fbaf31630efa4a9b376fa0bfb9abb6d557a3d5989a81f3c31cd0aa99af2923833a4354aee1619dd51d7016101474872e25c378b6b58b}
\pessHexLine{26450e3bfd1d132b4d675db6996b1fefe2e4933ba9678384f079ac173253b835a828bba7a77e69e9824ecb54a525147905625c833768b3c24c057f5bfb88153bad528220ae487f8360e4827bf0d4eabc656e0306c9803ec9ab922a3716601a1ff3a4053c8b4b5f452efc8e16f0f501bbfeee1d5bd8b46b78f4149e2dd8cfb7720ee62c801fcc7aa6185a2fd9bfff0c8f51053033af8a481b701466b9241b3269}
\pessHexLine{0cb6d7247357019b0b4ed22d18486c2d6b8a745f877a976ccf5855208e823dd86aa77a53e431b55e47a998921d3c741f386ce7d9916d6f7b7651e58424df87662d900d8b272954132ffd153cfbf19f168a087cfe4a724145fddb58cc22ddf1f8e091dd44a0a57da4199eb346fa6841ba6b4c61155902b9a2c652fe71ebeaaa8ca3c15ba580ef768abe423d5f69a1afb4cc77894be0a5b2958ecbbbf13aa228df}
\pessHexLine{23eeb016af26340c3335d30383c0545ef71779fcf8af167d11f682ecc201d47284382831c03010394269faeedca50aa0b11df60b0f000e3150f08dd2ba516e3a07d80a0b606d1bf3eac3e769251895f804b39b4b4ee32191475fcf985fa240516d62bb8dda4629fd14526e84c652dfa35a2b46134274ec066830517bee18a011764ce7bb237ae2298c1e522d703595979a503c2281fe62b3fbec6734dc6e635f}
\pessHexLine{90f64a0f113b4d50064dfd51a17ab843d244a5e83d19f67c97ca44002ddda96a0b098e8ee2020cec5e91fc52633257cf3bd751854d7343f3021d0303c85d750c9fa4500ba932e2aa01d55a72c0511c0ebddf77bf1b3f6d709f49102185ec63357b682da2253f503425c6dc561e6da48a9d4d4313a0886fbced3e849f40a206fc544aba19fe1cd494e9f303bab27ad6e8dc7ad301ae7d603488fc74cdfbaed21c}
\pessHexLine{9eb8a9f26c983ca5dbdb3a943dc014820870dce702ba216bbf293d6d1c0d626fe434a024c4a5546531dca7f6869674d870d675cc1662cfd2c8a745f9fb1a5eed449415a7c07f2f7d5ab78b3a7ba81fc6381ce86d479cae0d942df90f685f7a69feb6c170d31e633b3f4e3611637b9e682a8c1c30dc55ac708f3f695731a8e5824e3607d34d572d95045b4d83e1b066d7b0db2f8c69d3ec1ff6d2f4fa09d2e5ff}
\pessHexLine{553fa1bde383f713b7294384e1cd46e2764c8ede7b0731e1f0bbadc34ddb86498f3da88d306183d10f4c87c2505f714b463f45a3d144eefb6c3490e9c730621e5f442ac01e6e973de2c93e6a5a0ad587a8d571e880da72401fb22fb87b7d08114ff621d36eadd6ecfae168bedb670ca56e5a779474b82791bc10ab0a40d08a1b7753d7dfbcc31d5923798fce4d6f06b08d75f0d05984212e579ba0ba274ab31a}
\pessHexLine{de9f1da34be1e9f73445cdaedffe690f881e4b3b7507afb3b4286515949934d349645cdee0390a6ac06b5384115578389e854ffd1247e98e65978da22470f6a95c37f9b3bd12c48a7b45873d6409f0cf68088e7002fb7ec947dbba495021390dab2b18c8a37c3517048b7c59bbb9e4b92f81f3a4ca6d03c19bd7b3903b41d082206690c5b128e816b9f18556f07df5ff03577043a146aa9d2cdbfa6eb29ba9f5}
\pessHexLine{da86bb28c9df25f2682f1423de5e2646c86ad2065e017877b5cf12b37e3f356c8d69022f051de548463a23bd92a45d15c02a1a4550278e08f10d04359661f27a4585978bc3869f2c1f63274dda52edec418b81811e74e1ec171c0a5a00fceee6ea3b2deb5e876797300ad37ecbc875725f480c6da358b7e23b20a143bed368c6612a6e5d512c60b6872c1cf226484efc8cd8424a4034a32553fe0449074b64d3}
\pessHexLine{e13c6941ccbebb1bf5a7b96dae011d744ff5bd37cd1a323ad0db74fdbc3b8960d288e6e32c7b5de5d0a44ac9f15af620031ce4e7606f6b4f39c17fed25bbfa03ce3d191f987f630ece36671b078f041a44b805e6fe37b75bdf61bbb583e627b868ee592506eda8e8a1089a217a7bc05281c94e4514ca0ffba7175eccbd2cecea29821ef8a1e721a6a29aabd00e4259fca64761d9b53fa3f7641e37126b5f670a}
\pessHexLine{52b9ec09565b2c9e900b3068ca08d41561e60e6596d09b33ddf1ae83f92a85cdf180262cb332c237662ef88ac9ac2aa19b2828b6e13b7b9d669788a72e231144cd4b3992af05443c2ea0debb19b8a124c9a8028f21e841ec3c5dd545c82275643e0293d5ce06b226a6f9b850400654d8c0f7e3b157cbdc4e85d6769256870db814893a75868f27126440c4125320db2034ee3c1a25ee3f481856e607bf73ecac}
\pessHexLine{6eee325a1c0633dae9f89a075ef841f655aea8cd6e766dbb286b8ec739d4cc1964da4c3ba70eefa9ad6f2e5e0da11618edf05fe30183438de483b6dfd38a4e35a1d34063ea666ad494b7b41a66b95d80346711bd66c2a0dacbc4837145fddf89519591471a71b50f9d5f917a597b1a4eddf8aa8fe6b73e67f52f2bb7bb69d8322c613707139acc434ff542218bb239ec21966a0ff383f4e0e55931a00b23bb18}
\pessHexLine{5f7b550b3c73cfd10355fe808b782e2eb09ee12b7df0915471c7531f6b2c6cc2c8308af70a662db5faa72bbb9a992b518c7438a8a6824377b9527a9af17435f176ee7f00504b03041400000008000000210076cb937afb040000b70e000028000000757073747265616d2f504553532f4e617469766542696e617279457865637574696f6e2e6c65616eed57cd6e234510becf5314e2c0386b8f1d93038a3082}
\pessHexLine{6477b5889f8d0812872871da336d4f8b99eea1bb27b66f1c105a8e20214e68392001124f016fe227e1eb9e1fdb1bdb6859ed8d28929daebfafbeaaeaaee42a29331e044539c9444c222f94b674f1e8f232fa945971c73f9496cfb87eb4e071698592fb35cf84647a79c134cbb9e5da04c1fb577c5128c3afa936323cf63e827eef8de04daa2c485421bc2f9a0b9b924d396955ca8427f455c934dcf59c2bc9a5}
\pessHexLine{a54999ccb80d82cf9d12b7a596d0e20d3e12c69bc72a2f32e020e9c1f56395720df35ece73b50e1ab06ca63462e61191f3d880b16c92f13a96f3793bbc0965ffa4735beb19ab456ca91033ae64aac061a1552e0c6c1c7043fc8e23cc9c8b596adf32341196322e67c86eb2a45b79db25a33cd2449822634b24a160927296043193c432c8271c99159a1b033133c4a850d9522210cb00d5f9812278f1a80013bf}
\pessHexLine{b02d8b028c7920014228cd73a7eda29982c7622ae02e5d4eb448285709cfba249585f73863c68818ce3335070bde4514f4fa4120515653b098dfaff9ba390255704926c64782f2ce9e0207b30acde005e74cebe539e0d025f81599b0cbc7aad40291da830bada602d47fc284fc8c1b88637ee629ad7c5421b725f4c4e7d2e2a0875c1a07aefaf24153e38fd93c080cb7635578b59c2d9e70b4d784336be864e0}
\pessHexLine{7f82e08e69e1cb1f4a3aa5d5373f762864f8f6180e25adbefdc19f6deaa54ebc7af6b5e8d280de059102266981bae13c5c3dfb1e027ff8808e211fd20d4938904aba3e2dab664bf89474e942ae13099f5648c3876226ec995a503885cab845337a8f861dfafb273aa8d0e9d0e92820da3dd3918bbad32f6b8ef127da3641ef24bc4329832fa2b06979742bf96c91753d32b2fd3ac615e0b36d3a11d1c6aab448}
\pessHexLine{db91e3627bfbc64554cb463e468db52d61645486314125ff0be297c40cd2e004967cc130ecfbd96bf289a2ed3463a535ee3c3aadf842872c965dfaebcf70b18c8e69f5dd2f842f4374ce6f35bcdab99b91cb38e5ee728e90f80c4d9f7dc497fb72f6ee46afec039fe8ee86a97d9589aa4b8d42a3720eb30e8d68d0699308877e687eee509fde468ebf9229e3d88dc2fe5a373ceb395dade9bc6e99dfdf052dc5}
\pessHexLine{2f523f57fa4b7f3bec6eb22f1a7185393ca1233a1e602e8f078306ff91bb0030b1c7cd2d7043ef0cdc69d32fb5e2ba4f5276c729ad9f2c485bc51b3af1544cd4e2421565c6aaa9de5589c61791c123cb48c96c4957137feda12f1be36b2a8d90b33ac4788aeb106f8b6c41383f071a764dcfeb1efc968f169a702509854489cf042ede3d081eb4b500f57549c0e3c01319be509a568e0a9d569300dcbe7bc678}
\pessHexLine{e2c6313378c75dc8f1c613dae26fb1193c7edc7157831e57078e575614a8c49ac6964204900a09a47507dfaf150470137b58e30aff8e663b9012a427073bcffdcc622567ba0e32728c3a2169b4c9f66c54eff8ceb9b874a28dc1f0302b0015ba0a50672381a3759bdfd3da1e8c7fe9c90ad66b7f8836da7074b825aacb670dd2036cab4d217289f2321b6738f41f53eb04eef1df2b72cb6f8fceab5b4b224ed7}
\pessHexLine{ef65f59aaab1fef5d75bd8bde5d78abcde30bb01c3f03ad30c86bd8a3b2fc1469861339eba2dd6ad98d809618c8d5862692d63bbb92e4784dd6ebb35fc7e185717d4ffefd6e177abb53df0c0bcf2e37220c87a5af74f6a43cb4bcd6bd5f9abe7bf879b6bcc76f0e32e1d900ebb3ef0f65bb3a9d2ddb88a36cf57cfff08020ee503ff67fc03504b03041400000008000000210066be55f5f60200002b07000029}
\pessHexLine{000000757073747265616d2f504553532f4e617469766542696e617279506172616d65746572732e6c65616e8d554d4fdb4010bdfb574c6f360d21a41c2ad4541512dcdaa2e61805b3b137f1207b77eb5d13c2b942f4d656ea3fe82fcb2fe98cd7713e4a215c6c66f7bd79f366c629745ae532084c35c931012c8c2e1d5c9e0f87dd3354a25c7c9156576522cf74a5521b041f46f2ce682bc7d040ac4c1c6a15}
\pessHexLine{044787afc0636a3c64c282705068ebe05a5dc3049d05234b20383abc95309738cb1c1031455d26c1ba121317189c49ad329d4b30a52ed0ca0e883cd7735433a0f494161dd1e40b45a72287a9489c2e2da0e24c5d383c0a02250a698d48a4afe693e0945edff99d4c2a2f5a1ba9c026f44849fcec33e9134ce50f864e4c3047b7b8200f9044b681cb524f91f47d14a8b62d82a77dbb15258a09214205a7b0fcf6}
\pessHexLine{3b8250d0db056956b07cf855c782806cd0a52c80a4f3c589be1bf25b38ad14c4edfdc17be847206000cbc79f48ee00c2e900260bb0d4421835b0f19aaf3112c2cc486b89286c9111bc866378077db80215c16900f4f742628fa04b97da54b960339fbe5aab2246d62540ab7c0123aead43f3c03ec5a625184365b9c3b5c2b57254a672712ed5cc657bcbaf41673c71ff2960f9fd0ffd7745a8d7f0060ee89d59}
\pessHexLine{566a3341e39959bc27c370858d382d27ecd6079e61850010c650713467f53109ee16a6ac4f3c1bf3709f1847e26f58fc0de389dc4a46a959ceb8d856c54a76cc8299f35e969ace20a6b96900852ce24ae12d29aad3e842cec45afcdaa4b5e8a8517db0a57cb3372b315511275a59d759c94b4499d6e9ea885b18e94353a45edaa2ca63f935a647d3c59a1860836eb33084905b42663c3eaeee3077c4e57adfeb}
\pessHexLine{a27c2992afbed4d041dbc627aadeec6d6b509f1dea37dbe87b3aa079f07b94ca0453d9dad3b8d3aae8408a336c5e89aa037b18b7f6e419fbb65a59ce6194498ea99cd7056905bc92cc8e775764e383b8ef9a842fda4aa05e2f22cc49af9e9db05e94638ebcededec0beed3a79a7097aaff4f7738b0b5f98ab0fecbc0975a3b824d002f8ad1731e35ff983a5675d2dbf9002d1f7e005f588f2b64412055fadc6f}
\pessHexLine{c55f504b0304140000000800000021003f42bd94dd040000020f000024000000757073747265616d2f504553532f4e6174697665436f6d70616374436f73742e6c65616ec5575f6f1b45107fbf4f3188076c9a5cdd960a515109125311257643af1252a3705adf8e7d5bee76cfbb7b890d42e201217845e2b92f3cc0d7f2276176ef7ce7e49c266911b122f96e77fefee6373371ae7899611014e524130988bc}
\pessHexLine{50dac2f1575114eeabbc6089fd56697eac918b84597c8146953a41b34de1489ce14b36c936a4822f4e70512883a7502b184cac503208eeef7e107c08cfb59809c9b25d218bd2c24495921b982a0d364520f725cb20a922817361251a03855633cd7232ff9284e625ea25148c4ed0a20661bc426991c354abdc5b4a520a428229326181490ec21ad0689990c8034ace05c5f4328403ba38a79cc91bb7e90e0869}
\pessHexLine{ac2efd3dd92da5dd01c92ca50a4c0b9b924fca0acf505ab313242a454d8f649a511ece1105ee8435ce84a1f08c0b472365889032ba900a94664986bb89329672c35c180c83ddfb4120292543a96305f0d8fbadebb24fd241a00a9755425f1cf6c4ec79819a59a54d75b1cfb45eee3b5787a82566439553c21059361104c4f258aba9c8b03d784675138461ed634f2d228fd888d4d655ddf335aa1c8ccb1cb548}
\pessHexLine{22961719ea8dba1bb4b12a3c68395bbcc06488854de1d16030b874f735326d27c808f6078f07ee13046704ad2312fc98c31c9ec0ea973f7f829331be42ad607e1a041ca775493de1a0c749ea19a596c3ead73f9c7c1f7aecc2d9ab91e230a7e3d4c9ae7efbf9f50e3c80d5ef7f0187d7fd00e8d38b2a5f4ec83d56d7917f1dd37b049f134317c7aa2833e6e3e77d78f2947433b490d0a30b8aa22293e42582d4}
\pessHexLine{fd8de9bec673d8f28cea4c94a5aaf52a4e1251200985e4b8a0ef4c9d47e207a26d48cd235cd5ab0847ae5d997675495274ad1b268a53fe194eed816b2143963a76fa9b887de3fac55bbf4bd49cc6adb0db3e87c2799bcddc19a158b70000bd4db638ac377c103ad493d425f926a76273d71055aa6f0b3ce4ccb2d007ea0d3a00264bd2c3859b97dd811c56d6624797586342989a8b80437c198d862fb19fce77}
\pessHexLine{0849a5780487ad6aa10a7ab924e84d3d84efe0c889b801326f8e0ed7c05e6e864bd87a85cfe063cae81e3cf8941e8ee8e113fa3e74070f070dd6d7f1b7aac50d591cbb8d15174d3235e65b287d3d3bdc4b12d2d24c851cd29a2542c061a5d6eb10bd432dab9934ee31cc904c39a0d3392d9c9cecb4a398d6634397effd8ed90cbe50e7b44c7ace7697326b6e881d2a4cc50d51973865cdd58078c0e8c2d5daed}
\pessHexLine{7e5feca860d2474c95b8ba752e1ef70ea4c519ea2fb399f28b3bace21da249b4286ae67810c8bd77d60f35e362d170a7c71d8a7bc20fd97bf0b8df70409fc349c7dc0612a724e3b77d3a723a95681b5c9cd146acff138a4dc2da62ae4369f4c74e7f0362aa1fa11c6f445687e34e19e7ceb3543a8f6599d3a3ca71c66e52c52dbbe2ff2de25ba744ed211a6d9d14ef5eeadaf0398a596a4d9def3b99e3224769}
\pessHexLine{dc1581e5ad423516afb2e6577b693a96d66c766366e88a7ffb68d6fa0794505df3db4651ad6af759bdf9fb1a652264d74028f1a3d59b7fb68ede61dd676bd887cd7f3deb7934f2757f34a0f1dbf3bf14ea26f4e419b47dc80dfd200125b37a30ff0719bf77beef57b8aaeb27f57ed9b28e6f005e45eacef0ea9c5472578df10e406bc9bc81619b589343de4ebeb8ed8e6ec649cae4cc91a2157a4a3387593241}
\pessHexLine{d7ac28b22521522da87ad8a5b99b73a59caa8c06d09a20edbc4302ea8a9f50ff02504b03041400000008000000210080a67c35770500003812000028000000757073747265616d2f504553532f4e6174697665436f6d706163745363686564756c652e6c65616eed58cd8edc4410befb290a71f14833931f715a3188ec2e888864b33070c96a15f5d835e30eb6dbe96e676702481c10822b12e2980b07780ede}
\pessHexLine{649f84afecf68c7777329b6c8003425a69edeeaeaaafaabeaa764d61d23ae728aaea59ae13d24565aca7e38fa6d3f191f2fa391fd5055b9d4c938c9b935b0e1e98a25289ff6435b33a9db2b24916451f9ef0b2328e4f2948384ebc366514dd1abd13bd4bad762a5bf52a27a78a2ad7e582ceb4cfc8674c09f4e6ec99e6bad49e4767c6a6b25bb273502776d845d1bec1f9a4c5b05ea6da71a30428605d7b2af4}
\pessHexLine{92d39155a95e52ca8949d9922ad30b96a2bea5ca720a649e87a4cb24af530127a767a62e5365578d382fb1e5e018c16cf2951bd31719477086c9b257bae494a0465c17110de49982669aad889f339616b5f823ba206057a200a78a36319535955a00840bde8893052b5743c72857671002682eb8f438614dbd90e0290f9f4a6f4d4ef3dc9c8da3d1ad282a01ca214adccf6f48de3abf91a9b8a40365edeac058}
\pessHexLine{a64fd9969c1f9a02aed0d4ab99ceb55f1d5b33d7395390de37cb29c2ec5be1432e1defebf0702f5f188b94160f001672b34685f33a3908083fab55e9ebe2cb52cf8d2da6264758a2e8b9b25acd60e3eb829ed11e9d7fffcbb77472c48fd91a7a76bad98f53ec7e0c73059dfff0b39c1b50ac2eac3d7e68527a86e54cce9efff81d3d1dd21d3affe9374ae9e9208a0239210292b4aef40ce84e996868a1c8933c}
\pessHexLine{dea6f7291b0097410e2abfa2f873bdc83cd46aacf751fae6df1e4d51379c1eae29313eb65c358c881f98b343bdd0de0571002b4d29e4ac5be994e7a4bc174b14ef7748f648421b3faa1a17e246053202257ffe4a9bb7014e4e22a2992ed346e062819bda263cb6ec745ab3eca7a4681f7eceeb920c4d3ea042f924c3a31428f4107d4380c7b255818e2223ef61cb1994805776c15e4e6c6912e376b7b3058f09}
\pessHexLine{316d3d0d82598a1880f86062d179fea465bceb47a0b1d945469465e9457dfb3469ce106d6d6be3be6cec84003d4c037a28d5a8acf0bc93900eb256be37413dc380435f2453e62b3a091a87bb0d0e7707a6f3f514baed3cdfc60717340a0d5056129086f3afc989487275722a299a2b9d43aa59814b7b3473b28cf0978db2a63d354f3b233da03bb7efbe07e2ac91cd5c2f8bddea268d30b3c1de25732dbccd86}
\pessHexLine{00db99ce0bd26f9c4f0114128a5aa9dbd680c5407cd05ee71219c988bca2d53a440c277486f580acc7850ecef01ab8c3cb1cc7d5939d4611e372e8b7a62d2c28549e37b9996e1a943cb65d6edabc1e49fb41c39a99e5b1a91080c6b174d0008e0f39f7ea863d0597272512b42433b8f4710c299b52267f47edfe7de8bcda25933122cc4bfcc73535d52f5814d2f9cbdf5fa0cd7787b22de7ce5ffe11ec86c63a}
\pessHexLine{e92aa9d75aab756bdd50e08a263ce143454b5eda48bc8a1c71ce737fbf44d8dd56e4106e5b6483083239ee3909df8637a15d5e26f72e4cc1bfb8f94ce8005193acb6789b469bdb7e1b8e652dd0306e3f5e1897cb36d4ad7941a8cb26af5035be330cc27403e1bb837eb5075e6eaafd06fcbccccdb641748c0f31ecd8d6868626174bad9fcc6b24bbd2ff9fd32da7934c950b9cdcc9ed7f88ddbbf8fd96ccbe21}
\pessHexLine{b507e1e6794523ef53eb8d12f45629ba499d0fda284b8295436166e0fab59debead59625c36b62b189b8cb802dfebb28fd76511bf4bc9cb4eecdad291086d3a0bd9db5ae7caebc3ea99f5c6acfffd5e0751eaee387117f44f7f21c250615a3943115a632a02686e7734ce3f22c036f37b577437df8a811d71c9924a96d84b14b065f2d03ba0cb9701453ef98ee035ad54d93e8be29be1fad9ed5cd9581f9b9c9}
\pessHexLine{1e622cc23294d4ae9db9e5bdf7a3439d2462385c5763c29c7ce5ea4a8cb5980fffc5ab2b4cc437bfbbec193e3a2f5dbdc3eb6fc4ced5f0c9b9e36782bf00504b03041400000008000000210038ce3150e4080000c721000026000000757073747265616d2f504553532f4e6174697665436f726543616e6469646174652e6c65616ecd5a4b6fdbd815deeb579cae868a359c38934e03673c68135b980283388d}
\pessHexLine{136461a8c4157925de095f732f695bed14e8a218b4bba268d15577fd0fddb7fbfe88fc929e731f7c891215c72d1ac096485e9ee7779e4e9a4755c22793a25a2622049116b92ce1e5f9e5a5ff3c614a899025cf73c9cf58c9860ebd60a5b8e674e2ad88ca580d9df97ab39422aac99ddff2b02a459e4d263fbde2b745aef802ec6b8a87e6c9679ffe08cc411e4188e421645924225672e5039c6755ca25a3b3c0}
\pessHexLine{af5952d17dfcc6e5064fa7059342e1a3777cf37452c61c229e290e4bc9b230864ae159ba1be6592879c921d612c27715cbca2a0599a37c1907e4886f867984e745a9262967aa922810cbd40d970a961b4ba7ca8c9cb98c4486b24089ac149900a5fdf4b3c924632957050b79df6ccf9d5a93495ef00c54881f113c13eb8b8234cca5320f9e332937f406d0af97121d1796e7194a27b2b5be3767a948366f32b1}
\pessHexLine{ca650a2df739a91ca5be63c178a8760c9c91b97e96ac7329ca387d26b2d79244d7b7f1aaf7fc1b763399285e0679a1df4ed9edd79cc972c959a9e0f387fadf64728d4e61cb84c3af533881f7bffbcb6fc04353e2f739924ce1fd0f7fa2bb53f0e2880efcfeb7dfcee018deffe1ef10c1b778bbc0bb2f1396418417255be3e56bfc5d4c279388afa0c88b2a31903881575546c4e0e4740283a6f00b6341f0be11}
\pessHexLine{aaf4f3d53c036f2578122920a950860290c9d4277871ff18b9a0afd162698b53a01f223fafc57de075382525cb4dc1fd90c908bc9f674555da2328242209e5943770d5d099ed95db709e8111d95d695de844400a2d2ccdf73ffc5103a4ed315f90042a4878b62e63545d83e78cab508a625b8dd92e0296a72163b90e192acc55b9d74efa0039fb7378005e0a47707c47cb10a521b100f82d438f63f0f96995a0}
\pessHexLine{ea81f95895c8d4ab69b68cf0da85b16fec13442245ec6f496f10883150156f14e1e18d626b0e3731971cf9868ef445a148a761a0690b1ce171680973a1d5931b0cf8b564291eca54293570475c36f51f396afb8d7e048fc9c4bc6498f4a25798f064a4c53c7ef8b0e58b5f82a3f718efea14f036ce13cc6268680d065d0250764a8798949ce8cf30b7acb91f35825a65c6553076e598ed0f32ab81e4b08e5e21}
\pessHexLine{39d685212b3c1a56ff494bf907fbe2f768db5298f1b1b86025aa4a9df39c1a94d23925a71368d2ad7761746f53857ffd15da4ca62695d52ff9581ad08005d6230cc67dda1da30592441068a7da7d577e6d38f0bc6e2e3f13ba00332a353a951055aced654cd7e4db5e9df1b1c66a863610000c7e87b3c5b8c71bd47e0c151bf8d385c1bf03502f665d9aaa1d13ac92fc86b254c7555d73ea23a79a2e89f78aab}
\pessHexLine{bc92216f1cd379774cd23ac329ec9820cf920d5cb509cc7a1e9f41cbd12eeb8fcbb1185236c77629e62c1a51f8c21df38e1f3de9e5831353b19d1231bbc6664ad0b52d2f3af8daf4ea53059d6a2bb3fbe80ab3762e91d9178f5bfc8f6c7330201589035942d90791d3b0fc841ef5d2bf14ebb83430f93f0c05ab7b63db9d2a80b73b4319593c1523747fdccfe9c3364403e6295f337a951505e2b20bc41a3db5}
\pessHexLine{68aa4a1d92b662cdbfc9e5bb1d9c1e3843fd77ecffd1c9684fe66f908fc5286619d6a63bd7207cfc50ff9095024db246b04d0cb1982188e9e79319416161f306b3cf4bead275f5b5ed4fca8a801a86d66526127b85fe6a3fa44b7aa8399f5ff3acf443438a4551f02b2ef3d94813b9c0c90acb7e0b6bde3e3450eef8dbd4a84b70d3cd599062ef1a32b416e1c9d67f3383bd6442ea9c819fae601ed2b3b936e4}
\pessHexLine{4c53d955031a1eb6a7f7f229c1b9c5bbfd26e47567aff535029185115598426f3770fa550decf18ee8fcbb4a5c1f50d7d4264d91b87f3c9b34e8be6fe28f10d8f950656a8c316bb9a12e431fec0cf3e662d00b3a64c69d508f0dc7984940a79527bd7ad4058d25fcd1c8d1b6ffc2f2fcc9f42e14b74b1edabd17d36d93eb982235db7cb17bc7e9b2ad3dc692443cd8708478a817d50b11dda05cc2bfffeceab8}
\pessHexLine{175fe25753562ff5e50bbcbe842ff7e7409332eed2ce9a946fd60f288d2f49a2fb9c1f4832ad216ae6a161daa61de71390bab51d2f5f608ce0901972a5786400b0039968bbad91a0936c506bd36cde9bfdbddaa59d1071ca93f4edde7557f7da0063ac736d511ece158650bb83ad8d37836dc76b7bccb612f16c322eec6208e2cb3cdaec35ef1d4730b1c2da94b2243960eda339d18e30839d1d36ed25122c91}
\pessHexLine{48f71072a88ea6d79b047f617697b615bacc136ccf30e98884a6c3ab85999c7d9e16e5c631dc0f188a96eedac5666b60a535c053d722d6c0269b8fe3da02563b6888f74140adf7c11f045607d42a5be5496430324ebf8bec2d8bd0e322116520560abe7cfa15ac84c4c4febddd37f5c6cb8ec6df835c25f5c9565e18f4493084733992c5ef08736f9f7fccb604bb3cb7f1eaa2b5b74c99eae69d67110171c73b}
\pessHexLine{0d865c2a38044272077aff070872fdfe188c5bba4fb15007769b59478a5ed2ae92aefe795592433eca0296c6e976d75e2b7e77adf71bbee1edd46df2fbb82facf68b5e5aa1a1e11996ec687fcd9cc3d28d165e3cc7af66a29ad3e5b2be5cda062ea6e0a444be73b7615eb6a7cddf914eba7d8b5546f9764f717803e30684b136a63d2bd5b2a42c9439c9728fe89efadac21c33e32169fa6de392395a6f49236e}
\pessHexLine{a70fd7269c0e65ddf1946a0f1fa01d15246d8d4e22bea1c1395610bfc3dbfffc47a73711aba0c8f1915a745e76130327891b666ed581c36996e3b01ac01c0c70bc816ddaf69860b75887ed161b0fd83d16854fb7842c9eda7ad112dcdc6864aea3c509ed0de8d38414a9b48498f43292d6ebab8407b400c85701969e8cafddb6092543138a525c8b72a33b6db43176a988c958bfdbb2777f87699a11e21ee88e}
\pessHexLine{64a6375a34f6eb4583d9da36d40ded846385b28dff0965b5fb9a12fad2123a505144c70cdcd7777da090341a2603138c93d2c689b3646ffcb0a766f081738859adec1f0a9af5ddb40b6be0cd3e776e0a7d67781bc6ba497bc3494f972b47b2a739040301c007616e0589da7bf085bd4911b0635e7047b6e2c1b0bcd911c80df0791ff883d1540f2e9d373f6cfab32868e5c7a94d9b5312d4ebef3e7aed11b510}
\pessHexLine{3bffefc07f00504b030414000000080000002100887e919a5d0b0000d72a000026000000757073747265616d2f504553532f4e6174697665436f7265457865637574696f6e2e6c65616ecd5add8edc4815beefa728c40536e3383393b0a0610791c94cc88a404266a3441a35ad6abbba5db3fedb72797a5ab01217082db74868afd0728104483c05fb267912ce39e57fbbdd9e4d8236513adde53aa7cef9ce6f}
\pessHexLine{55394afc3c14b3599a2f43e93119a589d2ecc5c5e5a5fb6baee58d789c28f198c7bef4b91643d31e873ccba4c7439a99c49956b9a765128f4e7ec223196e5f0a2fb9116a3b34f55cc49978ba5d2ae95fa6dc03197f7e256ed3241373564ccf84596876ffdef766df679f0682895be1e55af88cfbd74014eb7b1e88c5968ac75e309b5de06a6c2d62a138cea28732635c6b11a5382263a6810ff774ce43b692b1}
\pessHexLine{d48269be6689f2857258a6933495f17ac6354d5c499569a684ce554c0cc350662094cbd805f702e695d8b13c13193c8f3d980c82c6798442a0fc89225631017e5f09ee331fb5674bee7d26621f789d8bcc5332d53015e889cc61a95051aee90788b80c45e6cc50d4950cb55020a4c36075b64c74c022c1b35c81841ba96391654c032419c20dda03085ec0d51a1e2746ff8c47621648d05649918100af13f559}
\pessHexLine{867640b894006580b1d01b21e25ac7cc9dddbb3f9bc5406ce6761ce982ac43264b5220cc3cf8cf676772fd3c4530129599078fb9525ba460f8f14281977afa22f6121fb4a231e340af62b94a54c41a4e08769231cac28cf3d46b12e74b004a86526f9f2439a8a6ea0158058013f5c04be11b4fceeab173098a69b06b357246ae7596fb6ba1cd12bfe2327e2932e0ef89b3248ffd8c91339f816fd19747e11a60}
\pessHexLine{d541f48c6f58f5e37102de9f49034f26f42249c9b211bf7d2ab8d24b307bc61e1ed29fce0408a473918299f1315293dcec17e8e8d2bbf40261c2fc862b898ec27ef7869db04fb7a9f8825d3d91b1866feccd9c5d9d0b0f2c09332e3e87df604af057902b27f702af5c81cd0cb397790c2c9e818b30abc29859cf8d4c6f6c9bbdfdd35fd8d0931963bf67577376fab3fab10bc68fd86f721eeb3c2aac7a998410}
\pessHexLine{aeee8acb1081028a57195f0b1723754b4c043b39616069e024dc15845eb20177b29a228acc9ecdc0a3c165a2a6ec8b24d7a016b3807c540d9b9dc05aacc7d52d189c565c91971bf1b4a19599032c4ed912459671e15228354462406ac43224156e21eb742029c55ce05f9aeca13f0aa4970152659034216ac32dbb6a48e834f894c014bc1cd216055d202fa792df018ef361b03610fde4ca53f0b29630e3ed1f}
\pessHexLine{ff06df02fc7ac8defef91f6c691b18031e86f8fccb3f08f8f8121471c078afab059680561fecd74d01dc50c46b70f61fd2e429d08287ab84053f3568ed020a01770a27438d17e469f321d84917c6027e2358a0510818b65620ed2d0b6e7149d2f316c0d8168b06b773db6ed109a4a379a29ad79e8113060c599b43f4a062cb1e44c8dba4961b4858362e1ce8621d5c930ff90f3989e152f809e471d7e3995e70}
\pessHexLine{df6ffc4a62f01c185a4479e8002761bee008a48e680e850f937630ec59a64e4cf22aa9b1f240c9f63372b0bf8e7a14350d854b352807bd6bc7dcbb842d9a7e813f1b39aa506e47e41606e8467d65e48a98fe5a5d3f291d050098e67a9007a19718ab099181f50b6641ff04dfa130b088d238820d22f806e66b871d534cfbecdaaee941c4eaf921fb18585c23518addc6097421b70073cc90f5013b82e730f222}
\pessHexLine{49f3d034303ec887f585fa2ce17f1243aa423ab491657544f9e62bd619c24400888442535b84a6b3aaaee039f204277493e20b4a61bb373ccc454164ac8ded1bd44e03e7750501606abdfdfa5f907c903798486db8f2afae91c3dc76d8958b4d9bc3caff3650d0c5fcedd7ff2ee427018b85f88485f8bb2e043c2c3f330a422816df80010c42e3077e757080c3f41dc8ebd86cc1bf20328c98b6556af4a0fc95}
\pessHexLine{cfce71d829193ca249550435aa548b955322e1b0beb5b0fb8440285098ef12d24b206d0ccb488f4ed9479007a34a16935afd1f34ec6078f48c61f28bb1fc346ffaf6263352f1bb48c53fbc540dbbc130e139541a9a2390161d94153a5437cb239aa11d12ba18f54094451ecb1b9a87bda71982dd167423503d16e2732c2273d89791a10096511f1a168da7d08dfb58be9348acb9492f3a50220b92d037fd6ba1}
\pessHexLine{6b9d3c7c718316a860bda4ed6cae78f888ba74a1a5e7c22469b256cbf9edeaa7f1fe321f25e97e9669231316745010f6d3794286e750d77dc8bf2056616f9d407906a7ef8c80800f1ec2307dc08a455a300903962b130692556902e7553f2abf01f3689986db9d5f8d47210d32ee279aa621ea3cd3324f2bcd544f9875033b6cda8e10e4dd323294739a6c9dc9881ab18ceb4e74888264b2b19b4b54423aacd0}
\pessHexLine{10b6f8c966a137c97c076e65eaebc3464fb0463f38065b5b11d65c9bfd160af7501a9caa9d49487b7cde30be93cf1bc67e45ecddc5f189d82445ebbdc4addd8ea2a2d1fa00bc8b06b68e496b7a92b0ebe0dde9e8637971421aa7fc8beac7a18c398a6172681af298d2e729db79fae77ae58fbdfe5214386c5c21b8ab8395c182062d65cd61e109a5e50a96d7940c901e7a50ea386df7a88e9942e03acd941af4}
\pessHexLine{88aaa66645e74b2f423e3cc9148c09da176bbaae812ed35ce93c7d95a118b455609b007401665e55c9d36c52fb4a3173b0bbef3930deb553d792bead457d96a7f93adb0b447bade13c04cf94d05cc6c27f59efac8e0e0f0fdba9a9b1433430d14697366c356c3d21680e66bae31f7d349aea9296c3f6402d7210e315814482815eb339279d1805d352e7070c86d661c598c9cbae73dcee9d02d2af4a06242fe0}
\pessHexLine{f11a77b107bd7f87f40f0db7a827eef1569a4d5d61da4f4ba15ce9175c2a7043bec6e34df8dcebbec511025651a4c2f383697e3f9001ceb9e66e0a1214e716d68eeb0eb730d93310b8cb7cd62e35635dfdd834b08152b8c1243f43cd02dd38082da12ab2d3ff07302ba9ce522b5375661692b2a4cac445f14de860d59c726c699b6c961b82b06472bb758f1c3669deb13dd83696623aa376eef57cbbad6da6ce}
\pessHexLine{070c6182ee3b6887ba917c48bbe803f6934e5eed25942e3ec462c1aca31f171c8eed8e9b8f205626935e907cb03061c9ac7d2e5abb01a4b80da386baa10b7c3c8496a181cf72cb907be3e8b37f8f525d9ad101d76571a20916c5af4784f86501d31dbca2306cff0cd5a202b6bfafc1b5bef98a4d9f5d9ebc0d5c17bb2a8fef54f242b1a06b493abaf4f12a4a9863c70985b0e43541bfcbddfbcce0b28ecda685}
\pessHexLine{16ab102cffbecd64b59ca01b8397200d21ecd2e2652a4488cbebc5fad8b8ed4eb5315e4b5f0719ec4eccfd316d1dfab15e1f2637b1d9b7d3b651c081b4d994c5d9e51884a833700cd0a4e84b3f782789012afcf71a48efd0170c45dfb95c4b7d96dc020d4457fdab8c9ea99e90aac48311bce5dc93bb0181a36e83dde90008b2ea22f43b805c5d94843f8603aa57ddbf16aefb49acc55a28f49af26ec3359c2a}
\pessHexLine{b71be357f9b1da98842ffcceed60057d81d87cb857284b7cd5d242e382d7d7778975b7baf53da5e61865ea65236742266888aa56e150e8146fbe643bed3f722f37e2d5a55b0f5905d4341cf76e2d4138ee05d8fad58502cd85a562af9350bab7c624584410080bb6b05db02252808953d8456ded46a094002d8a1bd5119cac0acc2199ecf24e16e7534cb67267d96c943cdaa7310041e71087a0293a8cd9ae00}
\pessHexLine{28152d65dfb7a91b7010359255bf65ae6bddbfee01cd76cdd1c1f81940e77801f3a4c0432e02e66a3e4a5c9b5aedcf86658e523b1caff15ac8903d327aa505d3c1a0d7367390ea661f52a87a87a37e6274af1ef4df71e924aa8e83e17b20e45d4ff2b83cb388d20598dee91509675ca9791bca2cf73061eec6d20acc7b7930f614df5468b717ec63d6683fe0798dfe71f982c97df68098554bedb54b07e20644}
\pessHexLine{e6227e54c14aa541eb05e55b866d10527aa7713708b09f3d613b63a6a8a64b8e77effffd8f859b5a20fd3bed5aa1b8fe7350e24401879887bf145b9295a84ea74e3db627fbb9bb11720dd5d3ca924800ad0dab1cbe33c806b24190012d04c3bccbb0f3f5c2ff01504b030414000000080000002100eb34e5e2d20900000728000026000000757073747265616d2f504553532f4e6174697665436f7265526573}
\pessHexLine{6f75726365732e6c65616edd5acd6fdbc815bfebaf98de485bab488cec75927ad1da8e1101db8d6139d843e0122372248ecbaf909463a32db087a248af057a5ceca587f6dff25fd2f7668633239292e5d86977eb40b6349c79f33e7fef4349b27019b35e2f5fce621e109ee4595191b3d7d3e9e03b5af16b769c15ecf50d0b9615cfd25eef37efd94d9e95ec92a813250be493675ffd8abc4bf93c2b1252b032}
\pessHexLine{5b160123b36c998625814552458c94346184096a2c2401902665103164a10feb399c2b59d8e3a9d89d157cc1531a139ee6cb8ac42c5d5411a169b8fa34cff2654c918901f9ea59af97c225654ee1f68618e78aabb2d7cb7296c2d5f02724477cf1366705adb2a2940f8e6951dce20982bfce0ad05150bd4e832ce4e942ac9dd284c7b7b5b8c7312d4b1ed0f838cb0ad8432b569237b7b38287467582f2b4a233}
\pessHexLine{1ef3eaf61438e1ac300b70cb9cc7cc2c9c33bc154e9666ed84836055109995a382a64174b40c17ac9257fc8ef2b496f448aabfd39225abfc2cc7f724a1376f182daa19a35549f687e2a7b1e19c05272c07fd8ff159ef9a169cce80df3f26e425b9fbcb3ffe4c9c9050787f0ad64bc8dd5fff8eab2e71a210377cfae1aa4f3c72f7b77f92905cb9e6bc1351fd7c487e0d24aef0500e9e00ebb3ec669ad39420e9}
\pessHexLine{5d3282e7b072a60d4e42b7d70bd99c04e0153c04bd1f676c3ee7016769459c8964cd157f7e242f0f8183df93d1684876f021101cd63b60f940508af91c7c732b32de0632c11604bc4e3e3cd02ef837182b21214f585a82a0be0c8197a0595403aa51ac1c71309852ce1009cf6ec9329d6771689ebf2259c216d45005c32e73ff6356fc8138155d00d50bf8edcc854f9fc54add6037308d30843bb8a63170df23}
\pessHexLine{f0e3186f3aaeb53e1024df95604e080056b0f00469b8fae36fc547711e28cc9729b92287df4048fb153870491ce03b64010f99f418473bf85b24006137c8d41bc1dc95eb1a6a9bf92620a23b10d2a2dabcbd7dd47a5b7ba8fb3da942a01cd16b46a2397eb6a2bb6027b4a28339677158fa4156565b08fc94e26e23ace63e40ee8db5bee7611595830010a52a24b4f8029f9b945688e4ab448cc90decfeec1591}
\pessHexLine{a00ccd5882537a038718e88827f4974d9e026a198028258be77e9e7d5c91c6d7c4b39401f9d156d460af0f1491d81ef1054111bc287410d174c1607557bfc6f01a8a1712c72bc3125238c9d2f896bc6f993e6465507001e9978456e02170228d2161151c905d9e8ae67d7800af1c5e09bc785fc870690044a3ad00119164c072358439d154cb3bc58f1f96905b20d7bd245390752c1eb4605c18359a8974063b}
\pessHexLine{df409036f600f85ff39263d240dded007179ea5118a633e2404b75be6c9d06ce412a8124dfd722d7f8d39d7b560ced22e49c331a0fca0f505e394de9c93310c6d5e013b38a4cf053db5bd4d30b934aee21ab0e9c4aebd4b9678ca967026ff6d573c8184702ecac3ac952cd46c92eb4ab4fb4e1272a19497f7c3fb9acb390159356329bdc17a1de3eec47863db51f58af8306a245058d0f356154211f56286a1a}
\pessHexLine{2c5de2adcec83b407b88db45c6ad3d5744a8d4d48fc61a9a63afe3c298cd2b14c6b336a6a885d61d48fc74552ba7a095140a481f187bd50ec4c4eba3e0978234bba141e52759e80714d0364ab55821280d11c639c137b2ecd4a5ee600ec7a0fa768ec1652b80d1b7a2402da070e45033da900015e8a2a049edd69bd0a32b63b86ead384b524b2b9dc94872b7310dd95a7d52093f4fc6a670441bb34f26976aa9}
\pessHexLine{366afdb169d9fb4c9ad0a0c83684a3855452772cec462c8dbd35b2da6971b62eb5cfb2f0d686f69f5d6607e19c2a826e31c24ad7b1d282db464117142129ebd01668871c422bcb417ee0ca951c4b5be2f3fefd58d8271710c1160de9ae026754584a536a9557027fec40b968054ad9da3355b0d17498a971233836508aafb0aff2e9accc8a19f8453b2b4c3b456f11ef5e560ee51a582d913baba7d8544dee8d}
\pessHexLine{0e50ba492d1d963e0275ad15dcd225eefd500f3424b9d181616f7470d1b8122ee8b873479a02a827cbd8cfe6beaac5e43d4d8d459591499c43d19405f04af354e4ad3a673da06c841591478031914524d3cfebc4ad5a958eac014963efd258e71ca5ff05376d561ca8de6dc57bba23a3346a94f2db7ab49b71d768751bba20ae29273e20658d293b12550e6b097599e58c9fbf38188ef7f746a3d1700c0bdee8}
\pessHexLine{ebaf8193035794856d37b44b0f935cb6c6249585f2651909aec5273402bc51b381fbca5fd8597cb41b08b34dc32ee61eb0d492e1753cad20614526b54006115131138baa7571eef143bffee7c2352c852589dbceba24654e00a8f9885983654917586dfce99b41c12acad3763db3f966798a41811180f7966edb0d7da59e77789578ea2b76fbc45a9384fa22dcd10e3e0dc34b75149c47766028052a88c68160}
\pessHexLine{d497d0e41dec83873c8d0b75d41f786b1fb1a18f0182807171b972bd454f4ecbbaaf50f411300d6ea6599ab285859b7535e43651545d7908af95bab8aba302bf56e9b6f6eb57d2a975572a2777bfbc96d41155019eb8fbf409ff968feb63a51e3635b190bd3afad88ec9e7639a586b06d5352f7878b91a232923665e6481f8bac0b6f8e7f7f53dad8333ca8bae2206b50685d970b8dad8c1daf3b14a2e072ea2}
\pessHexLine{50b04a4b8ec7d61084ad34cf21280dbf5a1cc83b698604e3a79f097ce97e9daf943db2a4dbaeeec13ecf285490187baae8d1a56167d5c34dd55388a46f9169e7fcb1d7c8f9ebea4eab2fbbe82cdfa5b9bb4ae87625efca1ab18eb9ff76ad0e10fd258ae10b2bc7b773479bf4ee3dc611ea59f992a541c1e00b4eb351a4c6b5bb685f51332a2aca6f4c636ef5c01bf297bac08192e7a31ab376c8d34a6b2dff2c}
\pessHexLine{fa42f9f07b660d520ba8a1fec7f96a532629d60066d710f429679f4cb494b4aa58922b9c6bb2f0b973d0f510faa51191c6b1fca293893ccfca3e61468fdba5df95ba4ed6dcd888888fd90ccb4d72f7d3bf20b5809f89dfc53cbefbe9df78e85b5e568384257e42f30108a44ec9e141ab74da3a3b8b66cd6fcc02d457fae72bde0d46dd52468da74af5ad53adb98bd0ae291418e610560ed4ff18d0e6716a97f2}
\pessHexLine{d5936ee7565dbc0189b202b95787652648c4c335b38fded6b36335e5f686ad31b7377ce89c7bf4a289f12f5ac0e50d1f316451f4bca1fbff9319f386cebc6197ce3e232f5a2e244711ca61b0ed6cd5f6f74f3c6ac3754e9005e97a0e88a6b4329bf036a4e78037d63e0e0e67e900a242b06842c76265b2a63a829d464af9054bebfcced6f05627ff95f4df36828d83ba77d6edebe4e1f7ea5e7663372b35f420}
\pessHexLine{68d29c1dae9308a2c948b481f0a4a3f9b5c5ae9be805942c8b62f3b0a710339ee6d4467c470318be3ab2d9e4afab631ac7427ec05f3d8ca9872a6423ad2f3e7869568c7bfb35f15d6d1b5d326a806c958cc1e34a468522ad92517fbddf9ac078c33606c81ab85566467d1184fd1a70d4d7f801d49c0c72f0daff10f71f504b03041400000008000000210084aaa56759080000c8200000220000007570737472}
\pessHexLine{65616d2f504553532f4e6174697665436f726553706163652e6c65616edd5add6edb4616bee753ccde918dcb485e477192a6d8d8495003dbc6b01af4227089113932e9f00f33c3d8da6281bd288af46eb1d8bdee4d2f769fa0f77d803e849fa4e79c19fe482265d9f1068b951149e49c39bfdff9192a591155a9709cb29aa549c892ac2ca466c72fa653ff2bae9377e2b090e244a8a292a1508ef3a737e2b22c}
\pessHexLine{943865768712a14e8adc71ee7ffa07f68ca9243f4b0593a252226229306017857cab4a1e0a362f24d3b160e252849586f510983315c60295f0d9a7f71d27e79930d42b4a4cf1a6e314a5c8610b7c44ec20397b550ac97521955938e4522e909ae1dbb104eb42fd220f8b08f4a27b2f7996a48bd77902ca64ec30e54a25214f0f8b42020dd742b12f163399442f4849348d384f359f2569a2172fc1158990ed0d}
\pessHexLine{90324fc0e6e6c68940a9b053b5f79e2760940ee3f6ce81e479181f54d199d046c4973cc96b571f14551e29d69adfa8c37ae3a2840e8a92d6337ef985e052cf04d78a4d46f45a213811e17351ea98ede19af38ecb84cfc086ef32f6985d7dffafbf3237621cbebf4c809e5dfdf00fbceb31378e90e0fddfce77d82ebbfaf16716b173afddefc6bc591fb1cf80c5396e2a8552707f565c42147386acefb131acc3}
\pessHexLine{9de3a2ac524e8a459ee34462ce668956460ff6f829c8f9963d18b14f989be465a50f70d1721879b036a13d520098c063eed4ecf49619ec2383e93093f1aee30034c1a919a04b62a88219c6a0c3d08df1eb98cc9e027f87c1cbcd9007b230fed82803b5992d605fcc2131e20caf219c7e595c04a908ccc75c83f3934ce40a7c12102b64e3b1dd6663097a0c08315a6cd280d45e912a93b318c4ce16acc8c419c8}
\pessHexLine{c2af9108934878402f2e7908cb71e66b40ad02053cfb0de914540dce8a3c5db037452e82ac4a4f59859580c4c0258ac10f2b66503b8fc553af1308a1ab326822abf919d8fd35bcbb73cae2e3d482095009c0239879fe3b9e36c16973e590e75112417efbc4f5b502b0025b2145f4dcb8b7be7c4697b41f38ccab9c9db3a79f3330a135d9ba86f2c16d52fa153200b3fdc27e21e5ce3dafe5b6596f06267abe14}
\pessHexLine{1a2a81884eace118d0f1686f18587786ab0bdcd8ad2cdf24918e956f3d1318f5cd5e5a5ab5020d006e61ccf33301da51da7632e41e433302322968099f8352e29bb84821544afb1dfe9694710ddac1863c85222d135831788bb31d58386d311321ab802ac82d00438a98fa4ffdc6378c0ea1126888e72bea11126a770265db8f04948a848a2a348133c9b33ace2deeac073ba47d3ef33cb273564776399e1783}
\pessHexLine{f15c9373811fb672f5c9617f04ae98b0d67f9895c06e074afcdf19f2a5e46dbc0d3d32c8abacb951e5f3228d06dc846f18539e86e487c022f7d1a307e3f164f7e1c3871384c3fe8652eed596768a06591a18f9c8f429735779ee7b1b781a6732ccc78e5a418f24539e02caf0da746f155aeb8de62e70d670fd18509ba207ec7e6c8e0faf6d8eff45404e3e0890b6e055e91070dcf1f8c1eea3ddf183d1de6434}
\pessHexLine{d9df9b3c22c440ffde08681b8f1e38f7b343e74df636b990a08d9a7660dccb6bb2e76d178e1b41baf7fe7419ea1daccf8a681198397c7000727ffba75d31cdf68efa338afe1fedcde030b01966149f504243badd0e0ceaea0da2b7cb2aaf49ab5468768457eba40dc815ae2fcfa64833057d1a9aa3263e47162311e5d69ba3d32766b4eb0e098c3a734bde331d34e463441d9019e21a84882a70be12e91cb376}
\pessHexLine{c9ff419b5e43615e4efd3eaab2391d0410834a9ce29612021a2473c52e70108855c6d3143ede2625acfefa0b3851cb82c5898283e182e213c2614c4b38951592ae81c8ccb468c05f842c202f48615ab253c97e6778f9044f427a510a3fe4127075440eda6a9ea328ae0e42f500842f3bd3c361753d81314ec6c065e2c1549f52a82cb135c49487254c9a102e93f51d656ca8b1dc2a4b5d978bfa727522434360}
\pessHexLine{282be19f3a753abec6740d305d5f2b0e2d4d64a5ae6b4c40ce004a4c84d23438338b6ed90d6fd1079dd69d14d3c760f0672b61aee543463e8ba20425f814fa83e2b2d6b3cd627c750f439660670b330294674f4d6d455131e4d4ba5637015f73a4eb982b3935f0f5a657e5361e75086cbd331eea70c80571681e4af8b42dc88abcc0510d05b89d497cd0fdac26abe79f55cae96aa8ca65b9a06808747036b1cd}
\pessHexLine{aa63d44995a349fdc678ebf3535b75a084159138e689dcaa11dd752bdaf2a0e8dcbeefb86b15c9a3a0124b5e9680dea1d896cc4d315ef394055e873ee3975844571797aac55aad509d935b58bbffdab9e383068dd6ae462000a50778b1c1de7aab5f73f8eedd36fa1951b70358af6aae8ea580fa9046567bb2b712f6046e47067cd44163c3d29394fe43fb8d27889206829e6ed1d643fbe0a8f76913886a7304}
\pessHexLine{581936e02cfb6ca9f1f62d9e301d751e2735554f84f8d8ecffec9150afdb97fabea13381a23e8ec60ea4232e61ef3eed9bdd0632a7cfa150769df542524a518adc966ad3ef37d61ab7bd6f1cd04e0bf417cfbcb57ad3987eaf6fe06907a1ddf5416873a902f8d869e656c364b051f4f55315896f6a659acc75dbf3060ae5cd4f652ee4ce633ae85cbd7f8f9feac32aac5173537965b1dea6c2ee6d5f61ed4487}
\pessHexLine{d7ab1d65480967cbe102108916d15cd05343d116e7b60da2b72387ce4dbb71b7171bb4d6c07ad262ca2c6c73aabc49ff6ea7c7eb7e32e9838a1c0049171d4b8eed36b3e9cd1a2c1e17e9572a4138e75ae35944f5cadfb19014437a2ce1f368058ccc9e4541a8a0cb6286758c5dfdf46f000c545a7a97f3f4eaa7ffe0a63fc399d5cf441664bcf4a1ebda5da6bc2c25fd1096a96704ab0f0dcc2fac276d8436da}
\pessHexLine{3c80e2552363732ab5820c8436a269cb73a6d9de72d65c625972e98be9d36b95a8bf418e46d774484bd27f325f47bbd1ec9ae6f8917a9fbabef7edf5f7befdd14d7b1f79fe6ebadffee836ddcf2ae08007fbff5fc0ef504b0304140000000800000021008640d1a5f6040000270f000023000000757073747265616d2f504553532f4e6174697665436f72655769647468732e6c65616ec557dd4edc4614bef7}
\pessHexLine{539cded909384020a5a4540d5950f6a26515a840425b6bd61eef0ed81e6b660cbb41917a1145e95d5b296f9027db27e999f1f8878d97858bb48bc0eb9973be73ce777e6648795424d471f26294b010589a73a160707872e2bfe682bea5921722a487531a168af1ac4bb0473349dfcc46824595bcec044c88942c24c9b1885846c46c20f85890d4717ebea0d39c4b3a04ab266968ac39cfd6bf83df3216739102}
\pessHexLine{176c8c7ac93acbf242c18817592401b7404d28905015248110bd868c28764d21a232142c575c481fd69f394e46522a7312d2d2a15f8d988ef38c456a221d87e7340319e2238203363ecea9205abddc784d84986971d07fd0fba808d56116720c670c278a8c58c2d4ec2dd5ebe8be6cd650386609855f08cb2a920eca006a99235c6554388ea42ae0b94680944cdf5022d4881225616b67437f1c0703460f52c8}
\pessHexLine{4b06838466633581db73d883d3594e9fbc87db18bf9fc3fce33f30fff0e53db83d7cef594634f439c41eec39801ff735baa230882a330798cb31f5a346dce60a7a9e6f8ded43cf8f588ac9d7687bfb309a2198c48cc3c583f1d66089a88d6ccdf8a7e9aee44e05c9a42eaa365a5f57c4da1239532e43c7b92682911126e136452ae61f3e23291110fc7ec490694bd5670fdc49a4053efdc1d6600be67f7e8108}
\pessHexLine{98d7e8bb1352ef6fc08f08c1b4524ea5c4f5119f9ee424030dfd1436711f57063c2f1262788fda488a8c5145fb7d445296cc6cadfba7b8eec66669905830f40a0d1b339e7f4d12cf71221a438b069d8552a99d68978b880a1af5348a57bfbe32afc8af1b171930d8ff09121a284d1bb8a319e2862ca2251b6e5da4c75a19e9f5b9fd625c639e5722ddef3160b84df1d6c5139856461edc762c0b005ad76b159c}
\pessHexLine{4e4b6a08dedb77ca12a91aabec66bf7426685482eaa7f1e1468bd6f6bb26996f441edb262b23f174000615b0c69e806baaf4806197dbc2d9f0e077dcaa1a6b4270a24d6ef47b47ac36a7818dd98099ad2ee388164e4836a665c067139e60db48db2967df3cdea5b1128511d6b1a63ad6c522e90ea7546098c2b22474717c6da4e4128a2ce649d4ecbf049ed231a961728e2c77a96bd4fbf284e7090ec740d224}
\pessHexLine{0e3448bb8b0284b7869757597b6b2030f266ff4e6ac40d5cdc1dfdc307e4142bff29feea28b43765d07527c4788072717f2b9432dfb43676b67ff87e676777f3f9eeeeeef2b678d1d5169a7ea41d1909ca47acc06d3778976d78be223175cc59a2e36498809ab3115327ec1db5f0eea53d4a1e31c6ea1378b58e20119bc225acc3a6e74b34bbb21e0d410955d0339d74bf819a4b7d86b9bd25e6e69ffe86abb5}
\pessHexLine{66ffaab56fe6306806f002834bd91833a1fba1c01a88cdd98407cd9525a97d79c0a3a70bd1abe685d6d3831be57492df51c11118023c9cacb594a64191b16bb8f46c7fcc3ffed535285b2c04b685347943337be47f3e671f77f5aafb64e504b57697e671711c75fa66765e2563aeab3e1d1074822a2aaa6155d95a1824215e7c95286fc0cdc9beecf2efd7e20f9813fe56cdc0e68b8de5e36167613c84269b2b}
\pessHexLine{3d08422460b51bb66197a4006bf2ee585802f17f9d717a1ef4b5d4d7bab511dcb706fa162f2aeff5fde1e26169a645dfd41e429445a815b7313b7a79db02d4d3132e740bf38cda398df27db4386c8edf6a96a745a265f001eeddf772b66f6fe0dd34f5cb1beb04afa06503d3294e6cccb9dfbaca56de9b9acd5fb6bce15932838b493ec4db3445eebbff31fc17504b03041400000008000000210042ed249b89}
\pessHexLine{0600002c1c000028000000757073747265616d2f504553532f4e61746976654379636c69635265736f75726365732e6c65616ed5594b6fdb4610bef3574c4f956285a6de969b008d2d07099a3886753050c31156e45a5c942f2f97b1d5a2400f45d15e8be458e4d243fb0b7aef0fc88ff02fe9ec83d48bb263d5b5530788ace5ceccb733df3c960e632f0ba86525d928602eb03089b98083bdc1c0eed328a5cf}
\pessHexLine{2623cebc41425c5ab667372069ca5c12ec4e5c7c76c0e3312761d9ceaf288f68a0741ed234ceb84b53cbfaf2985e24714a4fc088a4d4152c8e2c6bf3e167b04f047b43e13ce6df6ca61202c4a7e02a4b9010cf63d1b80651cc4312b06fa907228698b3318b4800df287bc0a22413a90d0f372d2b2221d56a1422ad5d039f8114273482dd388b04aaefa33691165ff7223796568b052d5d7cdd61e209c252a8b5}
\pessHexLine{e7f62ea89ba91319bd9ca293bccc1585ae978445b9fd1d54e4a5301064c40226264f7195513e5d40e15316d0e9429fe19184eb6bfdc5f2219536d0ee8cb21d4e22d7dfc9bc3115969552318c13b9054272f18c122e4694e0615b8efa59d87048dd3e4d84af1e5bd61bc219192190efce601b2e7f7cf73d1cefd3af298fe1ecc4b2844ff1a4a109d661160de33794fb947850f1b44fb7e1054b0554f4ff07818c}
\pessHexLine{cb59b55a85ca003ebcd54af18b3fc05feb70f9cbef30a85a803fb8b48f6b0378044f59242609b55dc251b122d793608c1c107ea84363bfca09a1cda2fe6dad6586de88cf2e909a8da050a075b456b55f19f44a744138a78e7d4a5c1173a8906c1cd24850cfa443aeb16238fb8cb2b12f0a4088e831ea5de08b3dfd2d244942bda90787f29fb51a079f75f7102a0d7880be2bccef5de0a63407f5e12d3e194d20}
\pessHexLine{0ee99854e7ceb7e84a298f38468a40c3404c3d257d542d8bba4c5dc5e9fb0f7bc557ea1d94c7331b959e94c5d535346a6ce85ae9c175387594fb2677faadb24a79f2b72a3c30da517fabd9db725a9d76bd5e775a08bc5472592e3fd7911f0774374e85ad8aea11f3b01aac0beb3574e64d5406f9a30da8ac130e23bd2989f4000e2909ecf40cbb0f8647e7188c2668107329985c916c79e2cc5057e59b4a126c}
\pessHexLine{55b2b8632d453e95d4b69230a3497e0ec7ab98313c0de2f313dc442f30ceb0e0e8e9b6914442cb2c80e4b526725906ea86f7bf2cba6aea98cb90c591c41e29aaddb4e0ae54c7a91b73efe61af31a6b4af9b2de22106b94e3758af16c830e4d83b62c8f9e9ab9283f56c503a2cb1f8470f9d3af79fc3d29f3f30fac060dc5020f985c26c5b22ca304170d391279846d18c51778608c263edb40023d922b077192}
\pessHexLine{0544cd119e4cd3dcb6725540c5735c33a343e539fa7c4c7971585bc37d29a7d42c557a111be250168dbb012edfff718de810537749dc8ee8e797efffd4308afaf718940ce166501bc401e6b79d33e04ceeb8214eeda515427d9aba9ce941ab44f066549c9600ad7c98682953adef3edc4aa2b4b19d6b48f3845c8ab084537764b7525d67471eddd873a6555dc6af7f4560aef0b1915e23ac4bf4553aee9c8b67}
\pessHexLine{55e8a3984ff0d2e18fe4cafc9d46853e351086a339c1e5136935472bd598ba333302e460d4a789cf06b40d57f6b39072e60e489804944fa36fe084854bcef19a53427f8d47560bb84695c7304fd2f2086b2d01de90b66f5cdc6d141be3391f63ce4896e79c0348f1820b7184f3c4f1a2ce1a709a709ae29aba66d654e335aa8672a08fbcf93517ef6a35d39966d72316cc6fc4eb40cd80ab41f905dc1064a825}
\pessHexLine{4e0ab0c4a0ed9f4096cabb271a1df3277c0c95bfff9287aba2ab0b77a143d15da14ac1f9e4532e802c3a8d036ffae80bddb50a7926f715ac4030c3392db8cff54934a6809c7ca17d6c22b16c1109054420bfa752b738946e68aeae490c897668e63cc931e96fed89c5629ccff29f5219ce315d5f870d393b5bdd7aafd5ed749b1dc75959995f43b3c8144d0795c244d898ea920bfae354e496e73bd592fd26ea}
\pessHexLine{3184bbe218260a611648fd278a32b826df110da32c2cbe07389dcaca6cf2c13f590a954c47c1b1e4de5bb46e6734ba85e108c1af2833334e5a7b2c5a6f30aadadae92da7d7f9180a7e2273e6cd9bf44d91aeea7db7d341ff6d4b5007bf864b987aa9b8fb39db8c0832438b7654f96f6e026b52deb4a9f5a4ed697037302f64001b574ed50b914b56956f7459b3acec268b7537292bbc355c5f2ebe9afff7df25}
\pessHexLine{675f327c747fac3bbd5ebb5eef34baddeefd77c8e9116eaf3716af49ee3c42e62de1bb95b12aa05d13aefc2dcc346c8da6d3de6a351da7d7a8373bbd66afddd07f08911b57c7b073ab31ec2cd46b5424e3858af4875454afb71b88b1edb43a4e67abd5e9755507ccdf40f957d0c078a72cca218619ef2457fd69ec1f504b030414000000080000002100172d58e7f70600003215000025000000757073747265}
\pessHexLine{616d2f504553532f4e6174697665466c616754616750686173652e6c65616eb558dd6edc4414bef7531c8454ed968d9b645b4453529196a6145510d4f223a2c81adbb3eb69ec19331e6f367900246eb9e1b2375cc073f0267912ce3963af77bd9b9fd2828a343b3e3fdff999efcca430699dcb2028eb385709a8a234d6c1d1b357afc26f8453337994894a3e174e6e12f9d1d8f4c02a9715d2a9e4bb5a685717}
\pessHexLine{41f0c5b19c97a69227d0e8543271cae820b8b7f551f0311c40ae9cb42207cd3ea024276034fe9330c9c514844ec165122ea435a82e6c928113d320788d9ba9d4285e5a99aa049141628ab276b242f5fc9cd5ce94d3b2aad85608af33854b359764d34ab9152b1734aecfac284b6941e495812493c969c516dc992131723a02518195bfd40a3d427c0ea548535c795861f0c2552cae74e56ccd91024a0b0c1265}
\pessHexLine{ad995a51704014dd91a873b5f5334c097826108136e824ce317e1b7431192b925c86f06c262dc62429eb02578449119cca198283be84c54dfe288a129dd6a9acc260eb5e803116b22a4522972b7a8839792da65cd82030a5d4d054ee80d427e49f4268369fe652e8a7ca26357a6e05f53497cd9eb7b0da09474dd0fd160a2ae92253b2f942ccbfc204ba580accdfce836dfa2f08441c5b398397668a3872d8db}
\pessHexLine{67d3b003fffc01874ac3fd2048e5047211cb1c0673d86b4587b87c620ca3c57e50b9b4e12b47a91ca39500e0f2ed5ff370279ca1d54f6017eec23cdca55f232a2957029d9184aa5eba474b3bbbcd8e36b688748db57470f71198424ec5e5dbbf8300fb056b51785091d26fa8dd491b0e6bcdfd10be586c7ae468383e47505669871d8ed804e2406bb44c4690d23243018691cd4821317a6a0fec94f2c06174df}
\pessHexLine{057d178c73b197b04ebb9764424f25ca74f1c7bc26996e2fe5350698cd50693962f491259d43b40e8294c90b0192730703cc24a765b8108c53148c5130bd5250ce458284624dcadfc836aaf93a17c29e6e2c735b2c841be2d1774fb03bb7e1ce1d248744a51275c25df4ba3df47650ac4682e85ba28eda81cb5f7f07d4ff4126dc2b30a93544b0ffb8d90ccd84e406be72f3c6627bb0f7a0edf6319a6a7a2dac}
\pessHexLine{9c2c611062c92a073b435c363b4c0c8894f7526284f1b0b1686a873456adc0a2d5b8edfd557083dd1187d7765f03289254c1c16c63741833a283563664d91950a6627f76f8b48d497f1bf6f70966dbaa15323f1c379aa3366a3631826fcb664115aeb4494e3a603eae8898ab977fc632d8384542afc570da54b7091a34d59c0f87bdfaeffb86992f40374dc889b3a640a92ab25220a178df94cd379ccd959474}
\pessHexLine{1e60d07a7d330c7786e154ba9755fce5ca36d3084a6eb7391f7607eec34617f1498c8938cee0388b4fdabaf0e43b6e4c8c567a61d4f24544c394346c82848c0e684c664438f188e61c7119e09cd491ff1ec3e78f1e2ffd4611def1276c41d565765e513d29b72d5faf07bc22d586bce31b5f16314eb2db9179cf1b02e601853f9f919554e9692875628802c6486883c4eb2ff23c0c859a8618435e8595ba90c3}
\pessHexLine{eb9a50e9b64a4b55f185f66369e9fc711437b1bf0fb5ed4e4ffe73385fa2f21215df01cd6805cd10f6399c7708e87ccdc49eb7b19ed72eb6f16d938bfcd39b6237e05a4ae06031f078364c9049b3b21b18fd69db8937b4ed0cd3366f6329c8ffd21125d6d546fbbb23dfbfa815b971b00d153a1bf43bf079bf019b5c6d0e894df50eb7ef77272cd2488364bda1f1408e711cdf2ac17c79a9f5c4e4e9aaa59b4f}
\pessHexLine{e1a61b4c77ffdcc4d4fd7c309136c1ac258be61da7d19f45dff8747aaee3e8cda86351a92a12fe663df89a04bfd7ca0dafa64e6a69fc9f8adcdab72b572826fe0b9ef1d70475818cefe9b661f30f94819bb3f94148eddd68ad5559bee3a3cc293f20c23394fec9589c42ef35d1307a9a60b69960d7fae27915e572e24e164abe966898aab99e24ca61e4ddfe6ff4fffe9796cd3785ebfa215acc7e34d74e7f5c}
\pessHexLine{7689f19c98d9105f82ba6aaf277ce99a6f66bae649b7d77fa585ed636f9d994e55721a8be4b495e08ef41097e6e05c26fc1ae73ba89fda3d228995c6e7ea4159e2a5a5c5e1cf8717f74765465cb1b63be03f161ce6aaf43c321bae62c3eb1d5e596421f50abe46bb3fa4d944c77ab34d99b248151b6359ddf0308857e6c42bb78e71410c5d0ad16394186b11e4159e09d30cd3d34fc6825411073da6e64db3a0}
\pessHexLine{fc6851999345bf747822c148a3b50c456863ed8d91988a3aa7bd33f34f7c2cecdef45820417e2cd062e989801fcb2ca2f318c5a6d6f466bcf1e4c2e56f7fc2cea7bd31e259de6bb2c156bd49c47204fef4e0071e841d1a6a1be41d3d75d9020eed857ecf3b7e787f83e78317cffd690a976c5c114a9f431a456cdfaa4f1edd149b92977eb63a0ee9a38cae8ad03724be0ff0987431fadd90779f6282c2442093}
\pessHexLine{91a1f1670fbbbf59601a1bd1519f12bc45eeb0e57af4f2b90e68996b1678560888503cd8dd90f30dd9f86f17a20e9544f757fdc5ec5f504b030414000000080000002100de4851805e0c0000f132000021000000757073747265616d2f504553532f4e6174697665486164616d6172642e6c65616ecd5acd8e1bc711bef329fa48dad45812908b92352219526447b6d65a6d20c06006cd99e6b2e3991eee740f}
\pessHexLine{9794632031029f83044172339053f20441909bf326fb24a9aaee1ece3f677725200b41cb9de9aeaaaefffa9a69161789984c36c532911193e926cb0d3b7d7a76167cc18ddc8ad335d7e217dc88ae255f165c99227dce639ef23c9eb8773c498ebe77af1e2717c127592e8227c02678c1f7596160db529ab18bcfe485e2a6c89b0256f69ce6329578181d7cf9ec75f022bb12b95417c12ba1b3228f84eee1d5d8}
\pessHexLine{77468b6fb236f89c9b5cee6eb4e589543cdf3f55b071ac60b73d50f9e7515d9f2b6940aa4f641e15d204a7098f442ad471233d8ea2ac50a62adc69962547f7a1c779aeb053aa58ec7a37c16305c268daa583971b917393e5c7d7ff52983e559d1b9904cfa43acdaec024e695d88a5c43a0fcfc2bb1db645a2c9873372d2223333599289e0abd01c554c3a774fd49b6118ae9087ec5ec89bcf0426afbe2c0b9fc}
\pessHexLine{986e12b9921147eafee133d0a014f9eb9c2bbdcaf27432d1c284d986d6a47cf75cf0dc2c05379a3df8c97dfc994c3eba778fbd5482f138ce85d6c0de0bc54006c62353f0846dd67b0dcc127689c117b0d76bc1721115b9865330c365c2a49e6cd0f031036686dea75c2ab02dbb92407aceb88a99cae057249384b32c877f3c4a046c65123c1a920d6c0fd8bd8f262a531118a2307c09ef63b162d63bd8233655}
\pessHexLine{f0dff51ffe3263d7dfff69c2e0a7ee7ecc69817c24cd6291b040a41bb36753f0ead2a9838412045333a0f15b769f9d7cdc2014c818dc40c2c69b51bc6f292af6217b8054a72e74514b909540a96eb76253772a359b055a5c964b13c163505c6909bf6166ed85da8f446ec00140dd8a5c89252ecc41ef6407cd048fd65e6fcfd9720f868165d2806b25130d4b13718fec096fa5d2262fc85759b622fb891d18d8}
\pessHexLine{ba0e9eb9c72e91d3fac12c8f58a33604de32b0e4047453262412b9d465a98b49aff91f6f36c9bec26aba854f670678b02944239b3e64bf4665ceba1f5bf636eb066991fc4a44a5ca336553eb0bbe1489ae48c35e92937e4e3a20513f55a0c24d2e0c05df2cd8425c6ca148e6728b2c417790a852f2fa4f313385ba88a2aad44bf8f404f21c7cdcc1c7461d8484762135b040e68fc8c39b2b4ad24815dc0c69ce}
\pessHexLine{d96ec64e683963972b73ca65fef4b2905bf4b39554afaf32fa33d0fb3465b0bc9fa842528f4ec065801c279d831a03b133f077be4ada67750e1bf231067232c30f49db5447dd62b4649cc98e068fd5cd387bb2e9181dee665ee74d6daedd87971bd8592816612a18433522aa33b62c2d10255c53f685cf1aea11c43128f9ab9a52e62ccecc29a550b3402b5db1afaebfff63931fa499220d31b6167562a074b3}
\pessHexLine{df087abd013221fe35674ea540c47e0abda197a4792b42b8010673d202249710049ab3b722cfec27a00c558808e35b71593e4a451a164a6ee790c9ff9c0bccfe9f1a5195bea99c9af411a4170d6afad94f3f26de749ada4196e054734629e8f9cbcddce7775f5c836c650f30af329a3b37e937683b74d61aac03eafa028a2e4fe45b118349908354dbb3cbdc3c5ca0940c935e3b76b02e3403c7054616efe1c1}
\pessHexLine{1deb9b23361c89360af1c5c37714861de50ecf73d728ac05dd2881488b63d839c9285cf73de10aecf7a8aeddff6574922b8d0dcd368f6a9cca3c17f5e88d32e81142dcdd15d4c4e34860b75cbf52d55b45f2dd548e46df40b5f2c6b97d2819b805ac92e5ab3cd5b03b75657feb5fd50250b15285f6dc31eaf0839a0b406349e972cdd585a8878cd5e26debe9b818fec087d58dd345a53b1ec50a2d1bb2131656}
\pessHexLine{22ac76dcd04763ad5d41e5881d0c3a0c3cfc227f9c5f589bad9c73e19c013ef91d9a70a0caafd8d279256c86568995fe5049f0d543a13fb4ed8fa61f0e146ec674c0569471ed65dd6141ac23ad615f54e485f245aa45c2cf09651bd648b4432cf7b5840bd3be1b5414f4d8664dd316a625a07468046e1d2e7eea5b10adaea861d307a056fbc86a1d1b70f71b1ca5ea87d613dd7698bf9c0b5ae2d84aa3f094fa}
\pessHexLine{14936b7f82dcf6363b3a1fbbfee11f988eae7ff86749b03e5bcc5b8974d154448f39e60336f48dd00bf0966095253139b150f1bcfa08ab42ed8192499b6a2257e68558191b06c75a2ca4a704b769328832d0dad7fed9e77c533e791cc7cfb3d4fd59b3d7409c8690584f8e2cb0a4301bb007f4d98574541a40ae2dbf3587d17b6dd03969fd3370e969bf4ec35c5eacc744c7c8d8f0250d23045307edb6c96cda}
\pessHexLine{ce662e4f0c2504e780b78d6d60b3ab1ec1e7413a4929101ca9311c63a6dccf2805ce668141000bb44a7f1f200f874539bc23b5f1c72f7201a102d90031b83de3088c99228638579961bf29b42134034ac586432f32a14cb1e45a6ab6a5267d6ea30c1741d382b819fec68e9b15888749e508644bbe94090242f0395b1120e213b4054b409051e00469a88992d82ce45a958a4ab71deeea04759301256d9f1ead}
\pessHexLine{47a61d304c35cdd5389c1c29d137c442bc245e167a52077d4267bd16f6738c43c5c1ebfe7d7e1894fc7cd7371005b977f8d2dbcf51706867974e2eefe2e5f54140409926973d74ebe89e65351bbd65062a99943965efba95017798833d2b2d5cb35cef2b3d8f5e6757f460a89e4e87aaad9511a2111143ac207e60a9f7208de961d8413bca8c05edabf5e0d005d9a7ee5d6b2bcc47a01b11873ee67a078b1052}
\pessHexLine{82329f64ba064fdacea8f4b8e0b0c8c741f52e22b040a9810433b5d3363833989664ea9dc521fa830b14a82c2c33423f8f7730034d4169837913a98616ff70d6b2c1295b6a5f6f1bbb08267e6caa3beb656d8d70fbb129a0437fef4b83b0cf6ac72a63ed8405da0c6f063cd3e0294a04fb8ff34049ea5c6a5d5f911889032d42ea78d702fe029c3e64df886f21c480e7a3ebeffed6b3ac1493c610bfa4d445c8}
\pessHexLine{63e873e03f9cf721baa9ca3da5c4460a657433e6b17857fa101a9009d4a4ab2c8f1f119eefaa611dce9fe0d50d7d76c54d65079c022f5ea26c2d72e0021bb06812c75a3d73d5c1fa86aea1fb95ca71b07d10a1539c549cdce9707a0cedef22e2324ea36654fcb419dfd6c3cbf562b7e1905ee227457c214c78507a8a764023b906df6286e53e7775827797e443d0d9767bf2e2d095689e965640b3f84e43bb4b}
\pessHexLine{14b4a8ef2b347503ab3c4be94211435ed7d4eef7867e47336f8d6d1a7c863f2582543a83af214ea6f71b38c9a1fa63150de9c2ea95c06278991bb7ea607b9c6eae7fff9f1fff5d9a19ede413f1fc489f42e091535d7949ecaf0ba91eb0b2348326b4c8b7a0469e831fe7d8e6c06a8e06a06de4d77c0213b4049dea0df4729cba39305224aa51e38cc36dca85be0fdab7adbda7b43d639e5df5dc6e2193334f9a}
\pessHexLine{7df319a8e0f57e233ef8b609d576f77aecbf7f659ff5dc46d977f64a0a55bf43d58f366f753c801ab90b1ee28c1c3c984c0ed74f15d121c9e4397cae1dc1c38aecb3c50d8f438beaba519d7daa9ffbda3343b3839d555a58d719edeac00c8d56659fadba75e094d0bea00241429fe343a9b6595290577cf3a643216f162d35101204e77f33ebbb942bcfda375b4eea8de2f88d6c0b51daad9fa3f3eea49365f3}
\pessHexLine{766ae9d4b8acaad1b5954d13f4d342bde2f72006681eb30c1643b0efb059ce0fa85635bf795f7a33bb85e55ed1607e7e5bebdcce23bab97951b6b32e8b0f6043ee460c3efdf82fef19e781c92a684a9f0fda1b2c76fdbbbfc374500dac154fb420501afa9eda1b9317f605a17355b8abc13348f926d474f7d0f5067aa02a1cf65e44bf7757d1ab6db1c651b3beee169c2bdd728b582fadc195256d5b54f087c4}
\pessHexLine{2f96ad7da13b721fee6d43e70d750303fa5ed145c55ab7a3ba02790d5cecf42251e5454f4fc48e41a33c0d2c4c3da0d6d894cd860275da37a00e0165b39b47f7bb4073df3d96bb28bf2272fbdb137f77524159ab18e69d3155f000ba57b1c0a2ad21fd945bf8c258b8f6ad8bc368cededa3b3c07600e0447a513b96188a83b05c741f25b02bd8d96e4f690462353cc59eb41678730ef6de91655c47e37742b30}
\pessHexLine{26505b78fc1d8834fc04da21f214c4daa0432aebd050a0b7b1af461a2797060d7772223e8dd1d57d21f0f0b54f1a62f12b9930f76757602edbd4d5e6d4c65c77d48bbbf0efa398f6f438eaddd9171f50f0fab54c77d8a949cb3043d82969711c80ea72367f7710e9517798f7a2a8f6b97d7478bb6005621a6cddba6511a934e6f0ed52878bc371ecf8adddcc6efb7dba2759eef1d984d7be994c37258c6b7625}
\pessHexLine{92047fe33638f6152f9112dbbc775da61ce689f772a9727c260dbc00db4ebc63d17634aa7fe3e94efb0309bdbbdb833a661e4fb065d56e34c0b37fcf68c0f40e704097ee47e002e5d186f101e87c3abf87ff3f504b030414000000080000002100e29055abfd010000eb04000025000000757073747265616d2f504553532f4e6174697665496e646578556e69666f726d2e6c65616ead54cd8ed33010befb29}
\pessHexLine{865b8a76b3628f2b05b19422a8105a94e554752b379eb096623bf54f9a0a7182cb3e00e28178937d12c64dba4aa14548cbc5b13cf3cdf77de3719411a142c6eab0ac640152d5c67ab89ae479fa9e7bd9e01b2eb8e2561ccaf810b8f641e526d802c7d216417ac65eccb0ad8dc339f41087859746337676fa04ae6f11f4b63270212c3a87027624b036b4180d3e6605855616bc02b72500a905b6299c9e31a6b9}
\pessHexLine{4257733a1c487d1be31fb52c8d558c991a35f40a2f555dc9926a451dbbc307d243367687572412c5a4c522741e1a6e255f56089fa77001d79b1a9f7e81d96ba93d6d613a674c60d9499dac826c205951defdb7ef23fa501a249d9b5752a17651ce6a04f7775fbbd839dc74d897d2bb18b9c8184029f5d8e84f169287d8420cf0a9db2872ac8d2e8caa83dfea8b326cd003fea4a15deeb947488e29f9f903a623}
\pessHexLine{a22556f8a7dc5e2111b5903d87fda149d7d2dfe635dd3ff766289fe05b8624023711488d4a065deb4dc1267d7642cb3969da0b431b032d0518a36131165574bb288cb544f718d7b1692bd29301cd8c7f87a5efa9fbd18a00aa99c172d339c7d6434b5bbb8619814ffeda849dc2790494d5be7aa91bb40eff8ffae4a8fc51ba237a848fbec41f3eb0414d173c1cfbe4b74245ffc6f6e661946e9163e37c5ac467}
\pessHexLine{990d5f42376687eb2c7aca0563a8c5d13fc22f504b030414000000080000002100e576cb052f0a00002224000029000000757073747265616d2f504553532f4e6174697665496e7465676572457865637574696f6e2e6c65616ecd5acb6fdcb819bfebaf60d14346b6461e4f1eddee3645e3c48b189b6c528f173d18b6a09138232612a990923db345811e8a627b2d50f4b4480f05ba057aef7dfb9ff82fe9f7}
\pessHexLine{91d46366340f270eda20813414f93d7edf936432119729759cbc1ca72c222ccb852cc8ebe3d1c8ff3a2cd815fd8a4a4ed353aa442923aad64f7c2a24dd71da280f23ead86f619a92976191a46cec1f858a45fe290d53f3ea38bf3aa7b35c287a412c4545a38209ee3807fd9f383f25af249b321ea67dc6f3b22094c7fd42f4e1418a8402ab8c308eaf24998f258b4928599164b460d181a4614c3211d3d4715e}
\pessHexLine{714a268cb38292300e731494d0198d4ae44522910171aa342155c8322a4a19a6642c431e251e7ce7665439ac502484cff0f5ad468e0809df25900f3396ce3d4bd612030c529a515ed098bc2b435e94196818ca287142d0819719952c0262065712311995c0c323f859d2485c51091c81459a3285c25a7d8505c601f418ea030815744a254c5005c84d7d42ce509f300374982a849c9328949259d9445920a469}
\pessHexLine{78ed914214402a4a43a5509c7e0b46aecddaa757a0c54124122ae1a5afc1bd16f2ad47721abe454c1053aba3336ee950848c83fa0d71544bc6642c4a1e2bdf719e5aa204892a2226a0ef84cdda6b48118e53aa09a66044348e9ed10ff914c625888f96544e089640e5b4ddef29104e66ac40f873c9320d94d2c03045e02f17e0a0e469ca26131069ff8ca83987e58a29cfc993b9e1fdebd3272f3db06f9916e0}
\pessHexLine{7c29700759d13009c8eba103bca021efcb92170cb0466f4ae98c15f3ca477da77fe0381c0ca13032dae172628c765cf9a2e3889c72f214ec34c7502223d09c81cef3d7524c58da1af8125c8681bdeb81670cc81751d28c1c69073e2ae3292d0ce197608c2a8a8fb401c8731d39b504808605fda9004cc0c7d0999f51aee811f89e7e79924e85f69017e1b5a15bd13ce657348511c751b40844ae2966e1ec3938}
\pessHexLine{7d31a62184cf70a0ff2c4d38a5d1339a1709b98fdf9c2bf0406df2df66e47372f387bffcce71623ab121497a10e930fe250894919b3ffe1967b8a43732735d789c969c1c099192cf1f3b84a4b4d0ae501a3f81c146cd57328620e4535fd81702c4ed1a3d04ce03f39bf45643e5dbcf27989b546b594cafd82aa3519d599ed4e1e537532d31ff2a4c4bea1f2efd1e565a88bc4c77a4dd9a1bc3f29bf73fc43462}
\pessHexLine{3105f82aae967a2140bdbd11b9f9d3dfc9f3bd669df9ec7ab09ab401f40b898ebcbf5f4b590f34a4eba116bd6a4c1324e4dc973a86aa470631c6724ca3ed578c28086c78bb06e5e8c5cdfb7f3a4e95ff8d47045ad0ed7ea1f9f6ac17e1e4916b74248f4905ce15245a743df85c433216b3d72d345d047f3c076a0a523c113c9d93f3aa5c6cf51423ac017547efb04b7636789b85d5e7027ec849ba825c2454f1}
\pessHexLine{61c0e99588cff0e1a3bd5eb67fe85e0e6b609210ea412236879a616e02c72c603bc5daeabaf816a1a6571b85768a6ab78ec9dbcd1fd6d2e5b70956ab5cb773415ed3b87be405d4743fa57c5a24419843128e17c7b06b591ce12cbd206141f680344f21b323774b3f111e800fff804a925fb432f01ad740c4c9cd77bf7fe391a1768298bcc1e1b01e1e905fc0ca376e8b549253a56002841334891cc1da3f8469}
\pessHexLine{cbe105d55270d396e98598fae3aabc355ed94bf0f550b31f61d66faa58ef95292dbd67d02715476206bcfef357d2fc725d531ad8a43b1f409470d2ee911b8343a5d773010250d7e83422c908a8d154d14ef75dbba655d6be81b5ed1af68d0aa7945c637704a4eb66e855aed09d3a821123dcf65ba7bac9d2131f0e06557476e18a92dd2da4bd5e6dab2e955ddf085969806a5b2596a477fd5c52f46c727eb13a}
\pessHexLine{bbc964a04260dbd9f59a98805f6707d7b7041e13db93d54d8eaf440add1ef43a9d2beb8c27afc93990f71ac82af1ad70ed2f4653fb015373c927228d1b2f5f2f455762a8ea83a961017d17408ec1279256393483019b2878fff1dfb043816e7dbd6b5748aef1f025022b5ebe71f982c5c0c4b015d86e32c8263368037efc576f36f7f1e3df08bc40d2f9ee1f154a7ad719251437bb7eb535fa8aceb5147ad563}
\pessHexLine{db71ecb860e862aab36bb63a8d7f4dd934014d94800dc06cee82170d5c14d06830d40a7eef1edcd7aaa9328a90c476675c72ad96bb181bac77921addcd76a8dc2dc0bd9cde10ac37472f81ed9d84dd170c8e2e1fe8e1d5bec868bc2501fca6e25621dc3b1c5cfe7c6061daebe9ddfe1133e574ff7030b0225d3e8054a6cf0fd43b09782fb33f18b94d6b86edf209fe5aa0663f9ce1874d942c0cdfbb75118725}
\pessHexLine{50d350eb33c383d8bd37ecb45603f8c3a3945c63594ecc12137150df814a1367b5b5824c704182aa31593acdd1f1d858b6337bd546b50c5d6d12681ec08f001768cc53cd2463f0a237b868ab9f817b1b9bc1f364ffbe7980a15cd8df910703802839ab8c0b48198d5dfd0e31320d575eed0c97940af760d0157cf14bd89fcb2ce06546ce4f3c7276713b30164eac6e054523da0e680c2f0f878b681c7e1a342c}
\pessHexLine{81454cdadb8d46d948d0c984458c7248160b49f78ee37c7d06eb0cf12a92ffaf63fcb08e71a3a34ac43598d74e352861f4eb140cde100751080d3b2a0ddb5bae2a85758b15846325e498c6abec810a7aaa8fab03e8cb389d92c0b5ab8da32cb130a2605fad05b02eda35b332a1dba816df43383a12fec658a897a337dc6163f7a92b00a8bbb8fb5a6dca1a0482cefe128613d47f6bbe49f29a159e5641abad9d}
\pessHexLine{e4c488ad2b852d0e278d9f7e61cc57af6cf7f4f5f696543e457a3c2ceacc831bee26e1606bdfe41b4837ce729e01b1d6e49786fd3d6ddf8e0d7ecbed976c74b26817abeab227aa86076c5e28b2d94c663ba7bd3a3821c0b2320dc424109c06f04b9a466ca138bb26fb1a21c6a1d2320c1614eb62b052e1a324e4b021db80d2fe56b92be5da99706516e6afa5edb9bae759003da3c3454713678e97b7f5d35b62}
\pessHexLine{58dfde2c842688fbd9a0232451d8aaf0ed8dd64ed89aab3b3a27ec85baabbdd67187b6c760d1a9a2d6abdec72c04162af3c82af5d9badee656257c3db340da3dfa4e0dd5e8d66c7704afbeb1fb18d886970f17516bf7408f3e096843c3aabbed3a1c7e08660b9dd2b660dad4fc2cc5d00e11043f3e26843a4bfc7a5bb6abfae3d55309b330d85ec7614eb0506a3fbcfe65584048758adc24655b59eae35a3f17}
\pessHexLine{d798e8cd635220cf615d25972634d56053ed1b99da856bb198d89a62d73652b80638ab0a18bfa337a87a0b8de00e310806c0a23549cd3ec31498d681dd7e9d5c1b30109bc663ea714d61e5581760f5b48617edb39b9bf73fa0b6df5229405d1278c6bdba65d8c870234b7d5173d0ef13bc7fafefc275abe6c1ecfa0e1a3cb6906c6c8e19f19217bfd98b74bc423679dd49693ca5d227e46b51dfa60b1946a041}
\pessHexLine{b5dd89e6b8bbe68af6f5a53ce3319de1c1760c8340118f5d3c078c14e9cbf47eb30caf719babff7e7de58f12b56631bc8c87f51953d427fd833a63a0d10b11d03bda5861a01fa3536e386bfe9f1e8d91e38f3bfbaa96d7138f9b2dc11def151b0e4d5abe8b946cae547beda3ccee6a70e8911d660dcd6ddd2dce293cb2b962ebf0438fdcf41f0efe0b504b030414000000080000002100d8ca81488709000086}
\pessHexLine{22000027000000757073747265616d2f504553532f4e61746976654b65726e656c4272616e636865732e6c65616ebd1adb6edcc6f59d5f71fa6472a5acb52bdb299c2868653bb011c9114c15026aac89597276499be4d04352970601fa1004699f8a02459f0203451fd22fe87bfb27fa929e3333bc2ef71258e9ca5a7167ce3973ee9759272228636e5959398f231fa22413b280b367ae3b7ec98ae8927fc565}
\pessHexLine{cae3a7ac6043307ad74d581c1f8beb6351a641be9e5605e766cce796d9c7253865451847f3f131cb237ffc8ab3583f5ad66f5ef3eb4ce47c06866acefd2212a965ddffe457701e72607e51b218f875c8ca9c4e01960690960997918f1b73c9523fe439485e943285e226e301bc538c5b575191f23ce7f93ee063a898f185904194b2824381b8b9e61269fa822f16911ff1b4406241a918013f6472c983317c72}
\pessHexLine{dfb25296f09ca45b55e1b1e1c3b244c65378c2a4bc79222407b760f3288e8a9b33291651dc5af8529432e2b259781a21f1c20f9b154df5b80c96bcd0844f5994bee239a2fa5c1b045e6a65b82cc9622eab4d5cef59189edfcc65143cbbe67ea994ac083ee569ce8f23f3f0db782924aa2a39615740fc23d7a48a67a92f506b4bcbca79e1894ce92661d7cf3993c59cb32287c9c3037af5005e71ff29cf50f787}
\pessHexLine{b4675d3219b1396ae19b041ec3ed777ffbb659b20360b8f825f292c0edf77fa56d07ec3020c81ffef8761fa670fba77f42006f6999d5cb07f03962be755aa4c20ced8e0073e58e29e2b0bd0982e1e73391953153fc058e65c582dc284af30255cd11e525ff3d9702ec8462a7cc091590073c4f1175e0f1910570fbe127fb455af02597b5cec6daed4e35a2878ebd823c4ef9bddb0fffb2ac22e4a8dd04b29a1b}
\pessHexLine{8fbfc7d33589368f5d0a70440a222f1ffb4c06804c646531c424cc6f904f7905af6fbfff8ba1fb94e7be8c9471bce6e419c2f16b8c3450ac33698cee8af892cb710388266a08ac9c6959015f0057b1a9c0d1f6186bb936b456dbaf4776b2377146bbc8b0373938d0e06fa6187b025d30413865e0f64964b4daa9c1fe5a73374c14fefb77183ecdd8f549ccf29c32cbb3468eb12cb7884ebb18207c5527802ffb}
\pessHexLine{1dbf194019d0d4aa4a2b3fa985f5445910ff8f1b02abc78e0dd0913a7fd0aa0db2fd9ebc65adbb6f16bcf233ed3febb45731eda91fa32cef92c5e52aefe0d54a5b0f616532ba5439bca51f8fa930e40516123b88124c2327700a2fc0d52ea89249448907df8f12639c9016d0cb546e79b17778406027b876d25b3bc5b553b5e2a2dc1a79821e8ac4948fee4d47f8b0674f47f6841e0f1df2f44f473612729c91}
\pessHexLine{469d508e1cd98ae69bc3915b2b302fe779418ce173c8b0ce8519ed6112c700bcf262eee93f8b0290e3690df50eb96a9fa84e993e344768f22012be64354a51114eca9808e31fb0bb9f3d192d11ee53a4ef407852a35ee16944589d62a49856e4348f60e38168e128e04e8d4749605247f3464d69011a254d6b1501a431566e32328834be81d761b68fe2e0ef15fe26b3464231242372119e36ea15244c7d484b}
\pessHexLine{a0c301c56b7dd8952e9d4129f1d87babe71a5c571d690d088168fb1a796659ac2864342fd1b55f9bd22455371261da9bc19a92d3caebb0b92a0d65942b21dfa95e02ec56a4d0e3c4b8bb89949c3a3c5da2b75720132876f8bec41e01fb9cc7e0be79a096fb55b88aa60d09eda2e2514122acad2249b1fba333b22362e2382a54022307d5726088d9aae1ccdf4b325fefe0fbaed3a4b09817982bf05387566ddc}
\pessHexLine{7e9a30a155a60b11078858637dd60b379d7236a6d131c260fb455b988989b2369ad7acf7506aeaa73fc71ed33798ad9691116eefa1d38aadaa53f8a81e60a648e962a0fbcf2758b4f1d3139117c6135b9d0785167ac63ad962b12406a90faddadabad08f71734a11261626469110559756882b6bd60213d8b06929dbdbbb28d151a7ae3881123ac871e43121fd42eba1eb072901f7eb94d7fa519e827e86fce8}
\pessHexLine{50ab51e74a0deb8a6b2b7e37f6672a6ed6342aeb9a948da55a53c40c8e802691efd6d628bc057655d770f4457d882ff2d586ed1a75ce9d363435061b409138cb32b442e32ab582bc44a482343def1643d5547a6c9e0b39c7f1b19f274c96c114aecaa4cff2c2c37e34e54bf08c30980994d7e30981470060e72156189a4ddcba043bce1064952189149ad757143d5d91ba59ee4527b399e661855cda22e0a9de}
\pessHexLine{aea945182d9a73d34ae89a86a34a84c18a13e760cba967de5fa0386ccffbea32413bf701ba1ab605ee6ab2c7fadd64326d56b931628c40771e2dbbf97edf3d1537b56b4a2c449e5cc4838567b5ccb58bd0da12b45b2b798107ad1ca0bc7040e13b347d833d58d2cf6deefa96c91eb674e836c81703c84a326cb72e10cc6866d530d6866ed2bd476f17b3a1a953bbf9965870a92abb2bf70d9b7b00c982e8ba8a}
\pessHexLine{893b1b686dbb7b3bd7723b2dc9769ec0bee2648f81eb0c5517aa50d940c724184e66a17fa71ac7f41a7469e8879cee2ac7452839664eb499bded2e04133256e44c0a9f2ef9eace50c7ec198be44084b6ee14142ecf38a696d733830cf00df855d6f83acbc9bbd64b4f55689f6e1e5994f2a0beee3882c35102df36995469ba9a817f71d7b1b561fb8e5269be7739b0e67ac038c7475c0dd41a75efc2ce3ae8ab}
\pessHexLine{17651b79c5eea261ed5e9529b1f75bb9d97888315e77c7f85dbdb731d02a282545a735ae55a2e04ed815763738f3f9053965aba96cfc5ab763fb601c537f24682a1b3dafdb79b8fb08c733147618f4ec505fd823cc6594472aa902c34e86a09f8fd60d86db3c7a683a7cf368b2753a9c3cba83f19036ce69631325a3fc1f3b57224730f40d4b3526f5edb74efcba7f04a35cadb3ad39bbd51a0c797573b0f733}
\pessHexLine{722ad80f700e78e05027935bbd7c3cd8b63bdd296735f4da8c98446ddf5d9646b3fc2e674bae38ce761e1efc90a54b6c21371f6b6cbe67354e39dccca3239eef69d59925a7eaffdb7edc473159abca0374e4acdd7e217e35bb10b5f3d6b8aa67743da474a1dca199c275c6eaebb22ac0b64c4c9b66a5bb9b979c4e8f6c2795ba27cd6d5e95f20627257d64e75267d38d8ed3bf3bec9ed068706803edd5d77e9f}
\pessHexLine{91fec52a622ca448d6b4d92d6eced730431436f03332fe307023b90f342218bb192739e888d8a6d89d2061f2889c301532f1b0ed36346b676041a04aa5fe84fd7aeb9358e0e30c981a4c949649b8db3fff63a85b4ff61508bd9fcffa656fa791f5ffd06b35f36b1539a64bd0dfd6aaedb172b43311dfa4228958dc9bb71cc75c03ec38fa0e14167d4ca7ae6805adad291f5d3e34fd2da5437d1bd4291f617e97}
\pessHexLine{736f32dd69f075cf3e6204bdbba9b95f79aa02a85489fbfff9f796ab83acb93aa8a825ec1a0582cf3ffb622080a634e69ecd34695d106e3ffc44fcfd814b4178defe607e481422be5dccd4b7d93443adff2f11ff03504b0304140000000800000021009da3287e9d0500002014000023000000757073747265616d2f504553532f4e61746976654b65726e656c446174612e6c65616ed558cd6edb4610bef329}
\pessHexLine{a6a748b6c2344e8002465d34951d20687e8cb8e8218620acc891b4f67297d925650945811e82a2bd16287acc2587f639fa267e92cefe50a2659196d2166861c02497b3f3f3cd37b343652a2d0546515e8e044f8067b9d2059c9e9c9dc57dc18ce109135fa39628bed14c1afbb655f64496196a5670255be5fa2acb59529c2a53e45a2568cc26f167b2c009ea2762a2342fa6d9269997d6204fce58960bd4afd1}
\pessHexLine{a85293be28faf21ce7b9323880b0cb60e2fc8a1edcff04faaa24e529244ae9944b562014558406984c21b3d0304d12381ef384a32c20650583b1d2504c3122ff4b26c014baa43b4db7970e293224c814291f6b95595120f727644400f711d1d5144c2618c3fd075124598686f0c01012e137430ffb31598c2295a3843ed37ad1571ae1ac60232e78b138d56acc456de12945cf49ff72e135a6a50bdbacd65ee9}
\pessHexLine{94209393a07695930a0a03d60c29b77b4f64a268795217d4e8fd9a31cdd9881cf82e8343b87ef7ebf7aba54e0a8c169f7209195cfff88b7ddd85ce34b5923ffd70d18303b8fef903a4706197d972f953f89c765e746baaa639318404466a7e9633497bd8fe4312a3e75395539a6c849076a3888d461a67f04ce665018747e051ec53fc2e4d2416fb771d6551c0f4d82a230742eeacd3e422b9e36c76e31913b1}
\pessHexLine{99b21c2bd5299a44f3dc592403eb1c8dbda2e39ad49ace4a912358695a94bc0812eb0a22a11247264f2202e625be41ada0936dded1252311c0f5fbdf3beda6865431b7319078effafd1f5194e298c2273a504ae664f598585d7ca5e694ebe670bbb166299f930bf0ba94d0f1f06f76b0a9e72c41f5b6d752171e9fb847d202d01993a50b38fa02040e5d5d4367b4b0bef3143d09fd2ecbebd4b1ad1b76b6f0a0}
\pessHexLine{f925f5b01c75b180791451bd537d6401a821ed2b3f0e2eef4fc07b4d0ae6ce23d27c748736b4e58bb1596419cc774039383e5cfedd0e2da1eefdaf44e6141fc1c15eb68bc36ed70d7f2d5f7dfcdecd26ea7962ee18c4168e9dc8ff115f3d5075be36c1e50d0760ff2631b7e4e489bc8b93c1fd15273fd6fb1dc977225bc877857c322d4cc5307b16b68392f20ca5b1afec89f986ba72734f0f1c4c94b0e3468d}
\pessHexLine{43b6cdb79bf17e91f4e15d367a0eaef358234b7b40978c714944a4fb2b3a3f70400743779585107048d421742a0436f1d392c4a95f7afe8fb96d0f553d16b71d73796af32ba4ff914b3f8c16e4a0be82f320dfabe0768a06f4d2d0300a4a8a059c538eddf61e3ce7a68805ca49312541696eae482e7a762e3258c4a6cc9c44e1810eab09d3e9b0947ce6e48a458e7e69cc650f4c568a21be1dd26510bc335375}
\pessHexLine{b535b38e681e739369c3e81c883d5ced585366adaa0c27cc93fc12175bb4d7eb771f3c5f05167ea676934f431e825c6a5bb2936baad720a8d194c20d7c2d9f187118e9bf75d4f33e041e7a43fec1fef7c392d7ea577bd5066acf3472edef577b96cf41da3dbb71a9e21e01b47d5bb56836f7542703f0c2071226f4332566a8a9360d4f4becbb23e7adc5a2a93c82167bee34ccc82ea76dc7d6160373d7f5765f}
\pessHexLine{42b52a21d5bdadb3340cd8dfe82bbd1b675555031b3131191362e8a269ab0e983b2df586619376f761d298afd0461ed231b2ff6809c394cd10a65735e27b1bb7d9ef257145fd8d828eff5ef47217f287c8da9bf356c77c2896e0c33debc4f4320e230c35b6897ea227fe6c92fe13d1f6f9cff6e4fea330c07c6c177203d03aaf36b76096d3876e3a0056c0decddee567d053c6b5f53ca7eb2bcf9086e9b4bb3e}
\pessHexLine{04dbad55712b0ab0dabecb30097ffee6a0d869005d1ba35d08eb4952ab594cc519cb7d1ee60b4a4168019d1d3e1e16f1c31eec247fe00fe2f50eb0f2b85783bcaaedfa77d36023dc9ebcff45b49d67f6478dc754f68f6fc4ce3604ef8eed83bd0e3589eefee323bf89e67e3be60fa034f6371a6bb506928fbd819ce034852cbb79aafea5b6a1840535691545541c0dbf3cfd05504b0304140000000800000021}
\pessHexLine{00f07aac51980d0000a535000024000000757073747265616d2f504553532f4e61746976654b65726e656c44656e73652e6c65616ed55bdd8edbc615bee7534cd10b535a9996763772ecc441e35d075e341b1b56020335d6c4881c496cf8e721b92b250dd08ba2687b59a0e85510a0e845fb04bd6fdfc44fd273ce0c873f22b5abb591b40e9c5d7166ce9cfff39d43394afc2214969516f330f05810a589ccd9}
\pessHexLine{f327b399f305cf834b71b2f160e185c892427a22ebda7812f22c0b3c1efe52c858845f4a1e67b8dab5f7e9662e03df9c78b2165e9107496c59bf7825d66992890ba68f65c2532bf7eefeccfa39fb72259052282211e7c267be8833c1b29c2f054b162c87e50885e1927d4d7cb02c092f85b42c3cc98b65792e5806394b65b2943c6241c6bc24ce725978b838df10212f2968af57f2c964026cc6c221628b220c}
\pessHexLine{594cead16c88520e3c1e3359c419a30fdc5ce530f6847b2b16099e1552f8d65590c722cb9005d8f26b410cf01825f312bf6206d402ea009ebd24917e00f78a929d6c0442e2264b8aac0873a4c54329b8bf61bc544310a7450eb723e7704c48a327a520960ab948649411a144827e621ede0d402b3cf6e02e6007b66d40204f8c185f200911c0e68ad21c6c0eb26585e709e1678e75f79e65c53c1259ca8144cd}
\pessHexLine{9f948f9ca2d62c2b49415927a8ec205e9ea26132f3f1490c5a809fe681f244f3f171907feafb0119417955e54c9aae14cf2530e8e586d6390fe2d2971f03213f63b39ccf8330c8379fc1d30064320fe0f0220845f5e0340071726fa5e89bc72f04de01f7d6883d26853c2efca5c89971f71363c18c910a3e0d97a0f07c157dceaf2c2b13b99ba4e446115f3f155ce673c14127c763fad3daf04278a722cd57b4}
\pessHexLine{6c59975c067c0efc7e1bb187ecedeffef25df5c806cf82879f057090bdfdfd9f7179c0ec958f3bfff0db60c40ed9db3ffe9df92cc0c7dc3c1eb38fe16430a8915aa5e8b50fd93c59cf521e33247dc026b0119e3c4f527008e2d01f58569860f01857521ef985f895900950d0bfd867106c4b218d321cb5ef1c9dabc8e802e014b8a2ab07ece1238bb1b73ffce39a832ea493adc34e2ceebcfde19f96c5e77329}
\pessHexLine{2ed96912814f0049a63cf3a4cc0620827386a1c36c309a80883d4562a01e1d575b942f79e8642b9e8263fb62a1124d8694cf559468679c51d4397ad97e833bf6d40088df27fba9c83c19281fd93a560afd9cfb9860e86290f071b2667667bad7449feb6cb94d9004a57cc5ec35985453de36197b51c4ccd6daeeb6685f1d299920d2a7fab2964df4c74fe923d002052de0c2803dfa8485c2cd9116b321a302b3}
\pessHexLine{812f94efdb265c9fe17148104ea27f211683c140d3da61f2fe45c8ea905af38d229102fb40f8a908962bf0296dfef62160ac991894419cc669726c57b1b6b62cc8c490ea226d0717782aaeb38662491baeb5ccd62417d07844db6063a7037bc4d993374570796b2fd6f46fe1cb0327db4451454297d05ec5ded8008624dbc314a0b3bd7d581bca6dfcb76d4e2fc9f277b4269178c43e1c46fb334967b778acc2}
\pessHexLine{fe390f24f0f64c59c9eee691fde7afbddc433522fe293f9464baf30492e9c92068b6dfb0388905463cd406fc75c45e81ec51caa5b8c09c8f5bb224c2e0186d06b051db3a841a1d8a458e3edca7c5da56490ed4bf77a3f70217ea36a4ad426aa40eab0f833a7fece0807870205541a5844f6a277da482d5f40bd47b19ea49cb07c8266dae927654274ec4539526d71bd49addeb421b67a24f8faa88ebdf7ca837}
\pessHexLine{0f302810c67a3c03c493b08f3ffa84c945d8298bf27314e53a316827a295c974181d4cd41dc057790b00eb55c31d32e81bd8ab8ae8089d8dc85c543e91e26dc625561c60e56a5d5959f1d7e6060f3993c699cd8dce1cea33c45a12879b6efe46ecf320cb9d50c4cb7ce5f21470a7df7c86dd4b6594fa4a1c84170cfa8f6169ef482c39a07280f1e073454e680e0339a5c8a4f89b29e488e5117f9d909a67ba08}
\pessHexLine{ae66e7f06c06404fe7891ad6ebce4906915791bd7782d0899552b1c2f9a81c89dcde06b230fb70580aa433f993b5872cf45584561104b034f35602db66275f41dfb54a42bf0401bb54322bc1040404d96257ad17be3ba7e6c10d31fdce4a26e02cba0c2f7d86581eb11d05daf5b8049f69f377c18a0c710e1875a0711c741745fa1574b30fd95719b6d5a478cc78b4827e5d7532445b2bd9312db412f0d660e0}
\pessHexLine{56a096b16fab46fd594a889b18760e21dd8a1cca0578370497f4eb6becbbae58903f4e14ec5fdf94316cbb0ad6f6e119d892cc89c0133d5af8d715059050e5d0011e12985dd8ab0b661b4fd806fcf7eedea549427d6ae26bf324520d330062672254d38bda1aaa1afa69e831632670a200fd6c28bc6a9803277d30622e1c76f79ea911c48c5b0e6c74a1bb9123b277c2a5b743a513535f6f919d5af0ac47b612}
\pessHexLine{38566514bcd64d8a9c9ad5f7ecbcb6dce96afad652e6ee4e978cfbe3b708266bbe97e4ad453668435eb157a09b5115de6508695334577444ea35c41d45bcc0cb4d40c3238144b72bddf6a11d7aee2c297ad2573d86504cb240f156640897005c40c8364f7fc953e184fcca156fdc64e18a752a28b4823897095b580dfcb235d0427ca9cf20ebe0bf4bc9102c01e414eb9c255a8b6d407bb10bcb217c6c63b63a}
\pessHexLine{172ac3d2d5b865d4e88a2f3e52f01333fd5522bf3e49c4621178818873153568ddc9f8f5f198b6cc83bc6fc7a1da21a9acf46d3a1a57216accece2c5ef314cedd59b824b9cc9c289d7c744676b10a7a8ea29ed4376196401553cc687333af174d83e53c6ff4d0ace4b1089c6a965eab4a71fde9f3c38be3fbd7f341d8fc76c08b00bfe37998e27f0e3f8e8c187e3e3e90793c9647c0c9f1fbc9e0e481ddf0f0c}
\pessHexLine{5a052234b87eac21d9c164ac35f67a42f45e081cb7bd9190f2daacdf9b959d87c62f14b5d7a952ef3d1561ce6b53bbee94714ec905f72b50d18d1dadb229400ca6e6aff906428a3e7683bf677afe0e74a14325ceaddecc5a4378500ecacbb2483bcfbed7a9660d4392188668116beee56863431c1d1387c23a11eaaea25cd5caa31d375224cd4fced195ce6bc0d8d0839406d4ce55700c0d45db1341781a5cba}
\pessHexLine{a17083c5027f44455811d01c801b3890186055650d45738e14ba8bb3d26719a4e4d168df999605dd1d94aba43458be435fc036cae0ad780c307abf1002b40f4ddb6a5ef1aba7c84d665f067ebe2ae1848b7b6e8fbd3bdc56b30e743fa76e12d5804668c6e4078a5575b9e2364a68aefc4511091978338e6fec641bfeb89199d05f09d91b352f7bc5d62d1271438f903fd5c029e60e3e18102f86d6998952dc40}
\pessHexLine{8e5317a5baf30e380f85ca4bf04f71024db853bbc6362f120d84cbdaa3451fe13a284b67b207c3ad4c36e80c9ea770739b1229fdb09f420d4454c7c2600166bb1461f651eb8a2cf806db3bfbbc4cb77a8c62d72a42b9542650a6bc1a6d0699068734ed4cea66110f3b06e0a1a82e06382baa2cec4a7c891709774e2edf757d3bab9be733f35b2985094585692e837c33a0cf6dc621e55ca9cc60b43f18b44f1a}
\pessHexLine{6aadd3659ded24ad6beb40a9d8880ddba3eadd12b955150b84d75ca5997393646ae3019d4e319d3415893e6af47060ef9de7e9dcbdb258cf86552da51b4bb7184f86d794d98e9211c23552a136c5f10299ad835aa38005a810fac21bc754e5b39af526ca18f62286a37e67ded5a5b99ac1befc7465247bb75cb125d7835e51b4c2dbdef7f28e610af1ddd625f5703fdc97f853d31d540d8da98fb02f4ea06651}
\pessHexLine{c102dff44804976eb26f6c9f0af7d90d7038b4fbb91d0ced7e3d0d5e4f6b48f226ae6c86d54b6a54b4188fe0aff671d067b3e3fe3f03f2724f08dfd5207d3f18ee80e5c31b83f21a12eb6a922bf47513ec74f32957f58bdb6a6e9431fbae30b9bfcaf376fbd545c7e8424929da52aa21c1550df0ed9cb999e0d26852ee8523ab5ae46162e8bf8642ba9e278ec70fa6ef3fa59a29566f56c5ee25da069b4dc063}
\pessHexLine{96da08c70ff0bc5dbe1a52a149e5ec7e078ac25eb292435148e1d496d494ceae39cef4685e0dd6410b0ec05b449af843bd34540864d201a58152edbd406d9b5ad05f5bb0aa173925bb4764931d76dac5baa507951d9cd6b869dc6f6e95e44fbda5841ca9effa5a2bdf5d73807edda4eaaea651eb08f6fe70ff2b806c1b9e82dfd4c9eecc66a5f694ad9a07675df7cd060e7d0da54cb0f4d2c1e5f32c9173e1d3}
\pessHexLine{9bf55b63d8aad4edc0ad95f5b05906a5c00fdd3ae3742f4ee2582c5d7a11ae1452976f5c976f97b2b7c0f4f5d0415483cd56d18185b804947ac0b7f246cafd46ca334624cee836bc5e8b6e9bb25c34cbbffa6ae38f3c6f9fe1a58d3add1c5276e5b823f346636b5c399c751d9836a767d43ab777d51b6b2df4990e345fbd6f3fbb68e766aaf7b54e8084716ababcd577d048327ca9fb93bdd0ad656be083fd0f}
\pessHexLine{bedfdd6f1655391965a5ee71d4ce2a3fdf350c95d5bbd89d44ca7d5b8c5669bb7c2ffd93428eb3291c3f5321f07aaa0f5d0b052070ea8e33655d559628eb22aa69f712eb383f53e7a77a7e5aa350a57d48702ae7bb5d03582f493718e0aaf22299ae1c62c42637d6fadada488b2639905b81ea504864f4ed9ffe461bb6f27d34c27d23dc34a214e17c2364e2e257917bb2d7e0a2ee6be53caf9173b46bbdc357}
\pessHexLine{486aedfa3baa4487a6abe1deeba3714f5aeed68f96657fdd409076e98662f7768aa954d2aa4a678d7e416ba3b9a7531587e3ce82d6ad8839a5caa6163acb614d07695f0baa2bd27b693f09da959d672d95a6779ab7d39d0615a5ca4276c4d7280ab932c56317a82abb4ac5f6f51d25d2bfa35ecaaadc98e0c4e3dfffd26f30ea3a74d54259406ef8cd0bf6937c2758fd2b06f77dc75c3369a984d5ed83a47304}
\pessHexLine{a8fb262c0bbf7bd3f3ef64fe0b504b030414000000080000002100e402836f010800001f1d000028000000757073747265616d2f504553532f4e61746976654b65726e656c457865637574696f6e2e6c65616ecd594b8f1bc711becfafe820870cb5a3b1d7368c60ed35a2ddb561c3b62488f6258b0dd19c29922dcf4c8f7b7a964b27067c0882e41a20c851971c1c20f7dc9d7fb2bf2455dd3d2fce835c2930}
\pessHexLine{424110d95d5daffeead54a655c26e07979b94c44c4449a4ba5d9f38fe7f3f029d7e2163e07954172a178166da0384477055901e3449752c1c77710955ac86c88ec32e14521229e58762f2092b7a07647905ecaacd0aa8c0c67ef37d77097cb026e983b5980db79ebf12fbc5fb2af36c02299e6096820ae09a490698899e5512a9e3cfec6f0654b63bae7d50298c6c352c5a0905ee022ee03e319fed005e3789a}
\pessHexLine{272c02a5c54a20856513b0946b508227e23bf0883086225222d75205e630a953a236c43d9779997052d86ce98d82622393386446f322e549c25622131abc88176842c1202b53502884a89e2117b515b803c6dd966d662e811942f29cb38dad6492c82dc41eca5b7191940ad872d73e12ed22f2624cd7eb4ea1944f44868aec982a33431cc9929ce839cf2562a545b646f62a45738c2965164b4bcb737433fa27}
\pessHexLine{07dcd5c6d8d07bfc96e7653c8522e7e8d31ebc1aec7832878c5d72a576042a36d77c2912a177cf955c89a4b5f0892c9500d52cbc80d8c2a468d69ed175a2ae966d07d15c73f6e96ea9445c4b6735f62e250201bda0a16006fb1722b35f9e246ba984dea45ff0ade5fa2517d90b28509d082ed053714bfe95408b355e45bd6223eea28cd7a03daf00bd90b9919df2bb4f812bbd048e283afdf5dbf4d923c0b8b9}
\pessHexLine{825c6fd8bbb4e7dd7204de129df2fb949db1fb3ffeedfb66c98f19c745bc4a96b2fb3ffd95b667ccdfc444f9e71f5e06ec1d76ff977fb098bda4655e2fbfcd3ec4932f672d569b1c8a020996f26e9ef30ccff0935324c3dfcf1b44c733cf4b24c1af0e9e33f6147e0b4a323fa57c54167494a10e28cf309db1b3738fb1fb573ffa9f21c4d6a06aff86166d5fda830b8cfadee130835fddbffaa7e7c5b0429056}
\pessHexLine{717c76ce269248d810fa2edaaf88f3acfef9c4fc44b5fc1506c04b76fe1149b5bb84fbd8f867d6dee6fd6d3a8fc1566016e24c66184ed788856cd18a8ba09510daeb37ac2c8893b5d2f330ae3016d2c6c4c52d4f4a72afdf18d3738ea53967be0bdb2102ebfea3bce5642eaa3fd6eb980a13047cdfe55f21ce0bcaeaa12339ded9092c349d36fe8b21123158e4f67c6cce4d9937ba992b8c5da5778d73ad9a8d}
\pessHexLine{679dda636e45c928dbafb2bd09807d52c5637117b069a22d88f546cf066f62df89c377d0aa2aed7b98d725ef890928d0220a5bb4d31686a78d6b5a28adddd362348a3cebfce7a394a4ee728766ab2dbb6e180647db60d5093a777783fce00ecbb5137fd5387f31aef4a0b1912cf4215b0dcd397bf751fae6d6102f523fdaf06c0dc8731a39b1c0e6a6a02d23df497e6abb8039a7ee475585a970e974511fbab1}
\pessHexLine{e0a97b10e6cf6d11991d46510422b912b71898c70061de38b796e680d492c9fc46957d9cccbb61676a025717588eb079a546376c997108753336afaf8ab2b34bce3587e068e32bf8f50079504be77c2c934a97f9d745d7135f171caf7f8bad1e101a2a6d9ee52662fc5abdaabb09db79d142f2c41fe8cc4397733fcbb0232d5ac436994dd412cb722c61b4781c0a9593e95b3624ef119241635b05314d0aca16}
\pessHexLine{9853ec791ef9e9c9e9ec77ef3488722e5c6ca5faa60ba796730724197a6a80da6c6b5c6c3836c71bd989849eb76d7e40def581e8e8dec39e3d5413dfbc05f99f35219589ab236afdc38d7b58c97fe3a25fa7d8439837085930aef16e5ba7a6020193b13db0eae697068e810d7003c180869290c7f1e23bec930376306a8d6f6d82d9ab1c017b9d1456d59c2cc17187289cba1b546613e1df15e6aa4c66768c35}
\pessHexLine{f30065aea58c77ad70f337f4f5d4b86b8ed167f46be62aff992d61beb1a1178efff93b1bdc98b9ae48acd8c6cec647351e46091a46bb135ff5d611d61375af09c0ce2129c0226cf0a8d5a2974e189aef9bc4419f6efd775d89818439dea29aea506e1c9d4c61cd67b3b01ee6edb2df7b9e09695c1f53ed90521f54729acc4a57bc90a5a68b19bf69644e5018923b0bdde94ed5c6419ee6f4b94c6e418585f907}
\pessHexLine{6769e67f4b9965744e9c6c85ac9955f25eee16f478523c1c3478f8a77f37b99ca667bdcb218cb88a47c03b7370ab84d3a79d6efbcdea20b05a64f06d9d7a1bbcd0f591a303168b951986ed6670c0ad2dfac822caf6c6d381515d7b3f3e3aeef9e95fffaf0eca60fd200719fa2870ea35a9b70a3ae79011dd8ca041923a30ab5d27e108136d87a8ec4ba9cb9f67ec351329bd0019d12fca5636be126ba1b13f45}
\pessHexLine{723cd9fc3245f60f0cb33e5071be7ff5237d0dd875a880637109a918700537f4f8429405260f9673a190dc599880ae948778a067a89e804347e456fb29ccf16387fb5e37524c366c0ac569db9090be8e395a684ca8150e1d147b16b393931615f62c11d0d275b8c5da691d5227d0cedd55038f7cfd4baceaaadf05c5fe79d90ce0324c79cefa4f6b1d9f0fbdc9d950b55954b20f3ff8a8ddc974c407475f6c7b}
\pessHexLine{36b26749bb8585566b816ee266cc8baeb3fc399c58f77fefbfff08c783f77a6ed9a22f3b81627cb4ef1eb43cac9aacc148b1f9f42121520f1e3f779c8c83a0b232605f88428709646bbd59f03c872ceeae51c7dd5dc944623a9147ed8e67a8e9a40667a21319e837c7339ced2c7d7faa7dc17921c25f98bfa6d182ba9c364324f66a767ab5389b1e43f7e65c9209e433767d73e0682b42eaf232d9a78db5877b}
\pessHexLine{6ddac83b3cb56883cd65fbd50b4504adeae96ca92b63b363cd1ed8a85d5eefb5dad01b6f1c82cde39f5a259e472e9cf86fa6ff02504b030414000000080000002100577d01b2eb070000831c000028000000757073747265616d2f504553532f4e61746976654b65726e656c5265736f75726365732e6c65616ecd59dd8edbc615bee7534caf4aae6559d2daeb629d14ed7a1d78516c63845bf462b14b8cc891}
\pessHexLine{380ec96186c3fd6951a00d8a22e965815e06018a5e244f90fb3cca3e49ce99e1cf909428d946d06a014b24cfcc39f39dbfefd0a988ca84394e5e2e131e129ee6422af2e695ef4f7f4f15bf61bf633263c9ab3b16968a8b6c93e067ac10a50cd9abec862522674ef590260939a72a4ef8727a420b1e82244dcc4fc7f9cd25bbcb45c1ae48b565c142adc179f2f817e453c9d73ca3c9639ee5a522b7427e4e6816}
\pessHexLine{91044c7a5ce43464246452f1150fa9620559094954ccc8aa04a599b6dcf95c9b4e969266613c21b75cc584ab82d050953421b964b914212b0a9eadf5e62bd4887219dc249285e286c9fb2979fcc471329a32a377004e7dfec271e0f4197949a5bc7f292423bea24b9e7075ff468a154fac1b9fc00ace647be394c3ee2a8cdb3b27daee93325a3365363ea73cab959d88328b0a62db714a15251bbd465edf2f25}
\pessHexLine{8fdaeb81cb9c82a940e4fa614aef5e332ad59251406bfeab197e7a029fb1f094e500e8213e736ea8e4740907fc734a8ec9c3dffffd97f6961b110a373fe1b0903cfce35ff8d8236e1ca1e4577f7d3b210bf2f0f57f4944dee26ddadc9e918f60e55bcfda2aced133c76429eefc9c66b0863e9a83185cbf117999506d5fe4390e554af265a918b94c44086ee552b2a80c39ec7345ce32c5d64cfe36590b096191}
\pessHexLine{4e4dac9cb22294dc1c728bc839264c09ae86680317a7a03aba0f747cbabe393b9e027fcef5b17cbcfca2043cc1ddc7c4bf7eaa6f0f2c26f0716313ac2077c30b34154f78e0eb15af0ffa6bc8b1598526a020014c013f03924f62df9bfe110cd3a1a22541d69dcfae8f0eb5a1df7807ae4eaf13cc0a84f270569de07a313b7075b6165f4026bb7dcd4f7c0fb47f4c96f7b06fc21439c3abce66d5830b7c30b653}
\pessHexLine{85da3788404c6f18896109f81e8f7c617410a8131cc21a920284ca6c259248e30e57450eb912f05561f23b2ee0de8f3f543b1529d6201d7bea3e67d390ca88b867baa4f4f0f28cb39a43e147de92cbbc3136b8a14909b14395d1821f7607c5a4bea4799edc9326c9a6b735f6412a324102e2dac969d29b15539695299350c58266c14667d6c7a983c9844c282085115809186b4529871f8aa78ccc317189f138}
\pessHexLine{44e119f8b7f93a248b19e01b5fd4810130472ce411f3c06f815c25fa9648d99a7af6538f94ba6042dabdf835c9844c033800b93c9b908b2b1b7cff1cc31d92d3248eedf5dee98c9347d07e61ecd0a6763cfb31d908a97eba034eebdca879500082d696ab17b5a3fd73afc19f54c96a5915b1ac607dab4ef1e6549699a9129b5d0b608decbbc43ddbc082f84fc42d8bac1306d59fdbc916af89196dd97e511a2f}
\pessHexLine{2dcd0f5ffe0d756f082e1d5673cf7c2ffae1353f7adff8ea28ff7244f9d35947f9dc523e1b51ded3bac58030a6d99a011a58157a35f3ac5b272f6c4751f43f716795b059de5fb0a9aa412503da444406ceb91c860f7ae9a5602be03b9c656a821106e5ac5010a6b7d69558c14f9335e83a0de1c33fffa3154496069dad5d31637c2d9c0017c2be57c9a3d844cb4d8ce055db01ebd03691f83feb8260c6bb34c1}
\pessHexLine{e7b3fffb26386f9aa03961118b5b08463bb67c0c245d9c2043a20063401f5901827593721592a7802e0b21972c1aaa875ddc26823291656c4d02af5a6db2a7a7c29882044d1b6092c8db24d974abf668ba9ab5b46973411c1643b338ef96c28ac1f76aa15b71f74ff34dfd46970d706dfa680e3e86aba3a303f8fdd46b8b5f77832014c5903034266140bbee180b6bacdc6559ed31db3e6f2a9902e60fa02bc0}
\pessHexLine{a4ccff50b0a19e5a8a4540cd858c8a9f93fb3daa21ab96e83488f30691aa37db6e6230c0749d7479b5e344e80ee9ecd3b1405fa31b0710304d678729bcbad856acf1accdcf96545494c2d882f2b55d5b02d44e2f1786cda63969c665dac533882b7460dd9316d892ec3e04866e21586d60b1100e5343dd74a267550f424f756b832d8aa698186a33b45b16e03676045a9578682481c88072697ed766ff9e079c}
\pessHexLine{c3019b4564cfa3b6672d74128d47b8f686dd58b51d5bfa72e5f77e39aa34347a43adb71bce1faa03fcd69e0b664f4d0946f7d9a9e9a0e90250c9d33281468fce0a904af175ac86c40f69c980c5584d6f038bf9500eb399601408728583cd31fa0ca30066114e2ac99665446c459658a4b472548b38cd86e50bedd2d2d214408b89d84b9fcf0efc2d8bbb33bd79dbb395ce1c8fcedd3e2e6e8bafbbac54559475}
\pessHexLine{ab0d7b108a8e970675aeae697b4dc9fdcaaa8fbcefb46af0d963b4da3ad4d5d3333207e41f7f62524044d7dcc33cb6cb4f50bb765157a1597ff0d075d6df346e18c8ba44ffe71e56fb0037939b064f8bbc9f1bcc84bbd305ef31dfd61c04ec1a3a40830ee93f5f5ccf9f795b5c307fd6ef75231ed8aaaaf1b5f516e303bdfd8e60b783fb769c35647b20d6c16ade7b0db3653c7d3fb850cfe1567d4743c04635}
\pessHexLine{7686bc5d1571d71cd616c54e41ac2dc745fefe05b0992246b360c7d460d6ee9e18f4bb95ced4a027850fa49c295208526dd9f6d90eb1c3c288d40ce2da7cad146a5c54646e20d0d281316ae91bf2826b914d54a4a25adb18e1d918a6f40ecf09ffb62dac15ec826308e8f5d1dc16b2dead9a2484bdb0dcebf7887d3600d04cb49957ad137fd9f5622773c1c575e6c3b6f66c662f313352ebf5779aa874108015}
\pessHexLine{6d778550df309fd4c34e5de377151d30d2986ebf796ae9fbf5e2d110ca0ae0e71d2fe8f5e34836b5e3e1dbef3a2d77d2bef6de60c188be518d0fdf7eef3880c5d87f9afd04504b03041400000008000000210055e85c7b420800007d20000028000000757073747265616d2f504553532f4e61746976654c6f61646572457865637574696f6e2e6c65616ecd19db6edcc6f59d5f718a3e6419af68c9970075a3}
\pessHexLine{2696220701142bb182ba88612f66c9d9ddb1861c6a8694b40d02146851a4af01823efa2540932fc87bfa27fb253d676678596949adec155209c2ae3873eef7c35425a5e44190976329621069ae74015f1c1c1f47cfd8f9a16209d7c76cc2bfd22ce61db7f6159f4c442c7856ec2b5304c1c72ff845ae0c7f091ec0f0b8102a0b82bb5bbf0b7e0f4f5921ce38c442c7a5280c4c948662c6011108cd212b53ae45}
\pessHexLine{cc243c51a5165c83c14f241f1c65726e6f8a2c2f0b98687e5af22c9e833060ca3c978227113c960d64dcf06686104b91e7229b0e03735a3224a595a2e706e971fcd4aacc123c079625f83795c453acdc23bc1eab14e9f204c6968d408a826be45364059f22b55caba96669045f218f7841699ee2a129184ac60a6e809f713d078db8095b56a05a8b80c440c12bb430111922de3a573ab12485e43a827d640e95}
\pessHexLine{a5f9042915ca692c1505f1e35519055b778340e53c0313e347027b627a94238f85d2260832967293a3259ded9c1d9c910f2e785c3a235978b4eb174e1afafad499a4f5e4393277a8cef129ea6685ab582474e9b116c52ce54503fd6589ea28d3c7720a8f3ffbd4311104674c0b36468d7f93c2293c82c53f7ef836089cf290e1739114b3a7fc6bae150c72d88367ee4e088304bf3d1119a4b0f8e7f7fe195b7a}
\pessHexLine{f6f5e72a81d3101e05803f151669597e4e88c16144a3e3a55d58bcf9a97d3a42676edd8832fedee2cdcf4190f0098c4b21f19ee3a9e268cc0b62604f297933fe608fd0c18e3d7bb48bec0a2441d8d0da59a367afcac81e1165e40b06db1ee94e88805c1a7e1580c97cb61ac24a635dee1bafda6f37229455f9e0b53f7a4642560e4001b6ef3d975c0506ed93031f79d1b9b350b842212befd3b14597c3c03bee}
\pessHexLine{be0ffc286749c2935a01af6b4dadc464b5b53eaaa00a79ef14a358698da90f5e78973b7db98e729dc6d6f79a25e53ae0ca2b8984456dfd16a5e2113fc38435b8e2189472049ebc0ebba03537a52c60d752401a8373a798e60e0247849d84fad106d2788eb7636630f3d125fce7d75f805f60d2eb70cd5a652b5cb49febd7a027b2970071f0aef8af98d860c65bc3be33faba0d1fc2dec68d5de7dcce8cd6e30e}
\pessHexLine{fd32af69c19a036f43ab13a2355b9598acc0d76a1a241f7519b4a1674dba497257ed5bf0dc6c28bb5f1b9b8ed8e25f3f7abe3fd8de86f76190c21d72cff7ad1c97ba2d4c43280f2f2cc224845770ef1ab3ad42e21c07eb9c9c672a45c578b957444918ed6c14db3d57795459606b652ed7f677d3353dbfa6a6209057b6bdbcda38c81cfcf7dfee4667d78068266586eeb4fb274c8e7d3974583117a1858ac303}
\pessHexLine{243b87329b282cfd2df47f0495f229e2a6d2c2c663cdcff0185b2eac3a9b521371edbb39d7884535859b27939a4b0cb17cb6511e7d1b6cd972fc39e41d0ce4b3b9a109624f6cd0a5e8d471b383b1b8523d18a8f7294e9d022eb3c8c4344a782c4d64c45f39deed734decd655e6060edb165390f836ff16ad9fb9d1acb76254a17a49bc267756c61a613350fec6d5b1d75f6c3354d5080a5e41c17b2ca6194f48}
\pessHexLine{29919dfe7a0a6b775d0111d6d5a79307cda70253a336fd3d5758375d37606dedf64c9fc30bcfe0f09237b8b97be40c0e23fc1d2cf53dbee8b608b8d476b9ff5de6e225ed01b6d0c0386cd7b33fd6921279ab075a3769dfc529767eb7f47150af0c22c039b7f636f76c84a375568cc616eb46abc8a00abbcbe6b3146dc58b19eabaa9db3bf728097465881db8e3ef01dcbffff0812bf29db75d4d6fb5013530ac}
\pessHexLine{d91084084818fad24ded0e3386f13fa37f576586652dbf4d96a828184b71a9cb6aa3a9efa5740f7988d2528eb04b731f134c820f1ffee17ac585480971f9eaea2d890f32293246ab89266dd9a43da2d47c2b5eb4564d687ce8ffc67b5678469de02dcffd25b9828b09b03f1bc7c880537d0d2509ca02559df8b97b72f341a7ceefe22d9cb0949d6ef8e0fe5a5e28dbc8dedb8853c733bb475cdbb3307fb30266}
\pessHexLine{2dc85e73d4d3888793cb6143399c56adac5ef0d1fae804c6d473d1b6945fe4123dab90736052aa985162a7cdaa35316d6a5b59bcddb1dd46f82d7584cbe2b682ee416f63d704decef6f607f76e3ff2eedc34655f4961cb923689b0ad8eab667d52a25d7d2bc8abc5304cb44a51b466eb5eb52f11ed5411185967ed8dfb30703b7496e75a5d8894119a21281cdd25dff2cd41c68da1557822dc69860d41b3d268}
\pessHexLine{2ff603daaafb5e049fffe5e819fa93c8fc2adc91aa58b27ee696ed26d6ac8867e49704862d55811e97acec21349f0864e8376a591da82930503c36ceb2fdea05c0b17d3ee87164df710e66b43c86c5777f131ef5a07360098757e868ce30f6ec1b96e7f43a66607d8c7e56f84e3da38a101ce355abca8cc166354537b88dd6da2571923526e657a86b9ffe7b422edb237dd5a1af3db47929abacb2f8eeef6c42}
\pessHexLine{eef656e61a56e4bb1a4c0c1c397faa74ca24d24ee0c8460e3a0e97114ff362fe5986c4738d00f6d54d9d5e1a983f6388291d9d7034c3e0cb1283e090cd3188b065c5f9d2be651b85d19819610e4e4b711699799a7a219bb90303fc1d315a3585a8b0ff5442937f0e41d891e4c30d8dd4cd360756fbb5708cc06ed7b137ef329f27551cf5ee9286356989ba29989ee207353d98558e5cdaea96a25d1c965f9bf9}
\pessHexLine{fe1b91986b5bade50ad3eade5dda74eb90b7e8dad1154ec2c889d4af602fb6d7725baabeeb2e75bc7ab52cc206a7dd3042328766fc099cd0d3b0197fd5b86068dac59b9f4643c7f6109b55fca34fb578f373e72854158bbe8d9895a343a9bd6be9a55d71d7b4edf546f9dee5411ae72d5724cf25613e1ad14b4ba08a8995ed04bf1991e60c14bd547f611d7308f522c0f33cb46b4ad4d8c8ad2a87d7cdf6501a}
\pessHexLine{7a233c230a01c722dcf3a6f97f504b03041400000008000000210078219137800400003010000026000000757073747265616d2f504553532f4e61746976654c6f61646572496e76657273652e6c65616ecd57cd6e1b3710beef534cd1cbaa91576dda935103b58d1408d01a89dd22400c43a076c712112e4973b9b295a2b7220f10a0e803f54df2249d21b992256b6d057003e7a0ac49cedf371f6786b5a95a}
\pessHexLine{855966db899225c8da1ae7e1d58bb3b3e2447839c75f8ca8d09d79e171dba1433d55782c5dd94aff52cfd135a4eca773bcb1a6c10b48120d965e1a9d65a3bdafb2afe1b71982921e9d50a0831550c10cc84ec5a1937e56a327e1d2d4b625fba40084aea0d5b757da06c193be46d408242c2f255680b5f41eabac8c9e35059c9a24706d5cd58070080e83b12a68251dd2d11785d380c629c55b01ffc26411fe2f}
\pessHexLine{3276db61d32a2ff514ec6cd1c89222b0ce4c9da8694b28f99ea4d99d1408e8b6269ff8588a9050e0fd52a1d0d0b493c68a12878037a2f46a115cb9a6d0411b52580ba9d916f9fc6ecfe15436041a79e326624a0eed8db24c53dc41c7dda42df3612c6a78dd0aeddbfab0b68a302a231869f195432bdcdad2edc4aeadbd20f82b726a5d2befbc212fa32b77a8035b7932174e8a8942f8a3862b38857df8f4d7df}
\pessHexLine{7f324bf60247123762ba719430dd732995a38e09942365ca77051020da74f460c5155e76a9386d757002720b47d1d4007271231b98a017b472648ca2a58a3e7f961a6af8f4e163389601fdcbc5dafadb5f4d0557696b4e5b31ce9c4f9cc2bfff404e7054905fcb8ab26907bc140c0c06b01fa4761680fd03125066ca3c3a0c37093886e036b137fa80375812146f883c2f75853790a7c08f4d456602b3c3a705}
\pessHexLine{0e9ad4e6fd2a613e18644c544324dc4470ec3a28cf4ff02d3a035717eba8cef8f35bf8118e3aec7681f9f121de4c3dfbb87285e3ccef50b570fda7e7033800f2e4808a021968a812d285a66b7bbe616908fd7a87eba91c97c639aa8fc1dcec68181c4fbc0e82e3a49b8bc47a8abb9d8b55aa3a23e3cdd09f7aaa3e2b0ff9c3897da2a91a3b399df98b58e34e63030a0d83d528f4fc87c3558d4b6da308f5d0b4}
\pessHexLine{5cfe85b233112b5ee86399ac507bf672088d495d8dbb466c69843b0939c245ead89b82821123358abaaca066e9f483f53342b4ce9f2fc18dcfac94dbc8712914011d7f972573db41ef5a8c3fbd44dbd0d5572b235a5c2c136e3b5fc12f5b1a9377ec517f45dc38b4cbed8a223dd7abdbec6d2df18aad57b684e81dd79f14b0bbc097f7a2ff68c0f6368225b0dd94d50db26444720daaa99ad0ecdb4db00e2fa5}
\pessHexLine{de986a5b2dbd700b1ebe2b7654f050e95b1a2ec4edf1721847d95073826d9e6ec56ab2ef26da86c76a4f59ae4209eabd4aef39c98f9feced89ee2aca03b7857d8ac072eac26180d5629ea709f9243e04a278d10168e9bac58d6325ada5aa5d585155846a323018141de8f3c19216334163f18cffbca7dcc444afaaddffe414a3edae292dfd6c8c894b4d137e8f660a61ad5a2c4718101e66a42a3c84e82bd033}
\pessHexLine{bc147cea65b1332e1f8eab0e491c6ae815860dba79242ab5bda8a734adf6db4835eec4c7fcb61b8773cca7c4a6fdb5067177820ec59f6050a8a7c4f067f71ce55e72eb6462c8ceaa0fe0f90ff00dad3f83ef9e7f7f4f6160f17114ba58e2b8f57956a844952d10d82c43baa4bd6fc9ff00504b030414000000080000002100d87737696b0500002714000028000000757073747265616d2f504553532f4e6174}
\pessHexLine{6976654c6f616465725265736f75726365732e6c65616eed58dd6a1b4718bddfa7f84a6fa456922d9798e062681d1c0a69d2343114621c31da1d6987cece6c6666a528a5504a29ed6da16f50e87bf9497a6666b5bb5224274e28bd68e40b69e7e79ceff7ec8c0b9d55922749594da5484914a5368e1e9f3f7d3a7ac49c58f0af35cbb8397fc9d3ca09ad762d8c4bbe1399cbcf74a5b224f9e292bf2cb5e55754}
\pessHexLine{2fb73c0dbb9383e147c9c7f458cb95d28560920cb7ba3229b7a467e4724e52386e30a1023dddc7ace086642049928b9c5b4e53cf6329c597a33973d8ce54464c4a9de229a3325f599102662a5c03cd0be1fc642a4c5a09374ace17dcacc88ab9c2a8616ace01a99c61a9a325b3541abdc0cc4c9bb05f28c7e7b0255afcb91f3318b5a474022ec9cdd056652905f630235c5e7007e7535d940293839a42a80566}
\pessHexLine{9972030270aaf96c2652c1e18906b3e423efa4df556805e35e712a9961c002b550a9ac32b8ebed990ac582fdaf62f860c23ae070c33a50d851323c48125d7240a5f8cae84cccbf291162a78d4d1205605bb294bf9ef427ebd4d4fb7716043d61cb38f494cdf8051c403559ee26ba0cd3057bf91567c64d3943228e0ec3c7d7c190bc9791a113ada175bcec3a6c63b261f87415bcae03235459b9a1f73d695757}
\pessHexLine{16eb840aeb6642a194864b6d325afae28c4023424030af0d2f6afa490330919c7e28e8059dd0f52f7ffe48bd92cee8497cea532fc3affb802fe8fad73fe2d84942f82008f7da3cded3d68d5aa34acae8faf7bf68bb4f3a4b7a603ca5177d8a7c197d4a633f325d01be52332db39b39764c9ad02317daa10bf653035f177cce2001462cd03bd4c406a19dccd00af69d4222b9a307de875bba1d368f43c01ed0f5}
\pessHexLine{6f7f7be4e6f7b7156aba2abe5473c9cf55aa33a1e6a398dc322c3ba64f226b885c66a15374b9df82c10d88576d68d6d50a3dc82a68c31cb2601456ae55aaa8a413687c888f2f7aaf4552633a130b61fd08ca9825652b7b88d85a497d1d87608f0287aa0a6e8274759501fb332ec5d4f72d97ab446ac8eb00f54b5edf6017da1f6b041a05ad9a053199912dbc2420069217188ac6a5b95721bbd1076dff4d1095}
\pessHexLine{62d2b1b49bfbcb47fc19379a5e5c6d9641c8d9ae52e8b18db1670f75e6d31d2ba427dbbc3415c07c0df4e9391d2193bd223ee1d79b3a2c6e4109046854d0ddc3c3b1979b8073cb1af460e33b4d19bd4729e70cd591cffc5ca79fb6176361cccafb163e73206b68973b6dee44bd9be72601ad31bbf3e3d93ef32a1e189f83d9b32e1bd6f13172bef6c34fc308ad38a41574cbeb9f7f8289a336364b081dedad84}
\pessHexLine{866ddcb085acd49dd9805880bca99e3c546f032b8e9f9c869ac1eb6d04036b3bf13573c1baa386a50049d15875d44acd96356548f78e57cbfebcbfd50b24e6b76c79bcedbbed2e83d935f824ecdee88807a1c2fd1226d3e0fe646f7cd03f614bbf1e6e22166306edf3dcf8a2ded6b3cf4b5ef4bda535c7e92e33ea201ad474d4dacef9d01fee867ce1052dbcbe9bc3181aa9c2fcfa4c178538f167adcaf1031c}
\pessHexLine{75560795aa1f9b135f57f302e86d958e7a53eebca89d692ddf55f76a6bea2a088028d4fe285814729f329375c5ecd0c7e9eeff57c98ebd0f75ffaf8525bab555fd46cc73170406995ae19d998a8cf75b6daa713631a6fe0c5d940cc747ff4e7f1bc846e2c6773ae87736942f82df247d7b956f5b6303542c9e5beb797f840b8db2dbcd19852292f8f8b66e689c474ede364f6b37e1d811fe6ea03a0ee16f699c}
\pessHexLine{df76c3c163c70b69af908572710d34f7d075974d629f47f1d8ecb8d7809b366be451497fc7828dc8a35cd1658e43578e8b5bbe1c84400d7cd6af5e53ad9d52154e7a03c285e4fb78e3f2c74460f8f35fb8a636d7d7a4beea6c8adb4e155b5f74cf00f05f8859977f2bbc1f04ec83807d10b07717b08dd6fe97f50b77c69bfe01f40f504b030414000000080000002100e4b55df4a60a00002927000024000000}
\pessHexLine{757073747265616d2f504553532f4e61746976654c6f6164657253746174652e6c65616ed55acb6e1bc915ddf75754900d1953edb16697c44124453331a0f14cac411c8c41f714bb8b6449cdae5675b54439c82e08906d8020cbd964917c41f6c99ff84b726e3dfa41b229cbb233131b90a8eeaa5bf771eebda7aab852599d8b282aeb592e532657a5d2867d757a7e1e3fe7465e8b33c533a14fd722ad8d54c5}
\pessHexLine{ae8127b9e0c5b134a7ab99c832592c760d7aa97476a4a559ae8491e96f6a5e987a1545bf7c25d6a5aac494f9399548ed3ad1e3831f453f665f2f05132b698cc8186fa6b354eab496a662aac0e399349aeb5b76e5a4b2aa2e8586544992aa282221b95ac894e76caec5552d8af496f102228b452e98160b5919a12bc8124c1617d001ebc9c228663097a7a6e679248bb2368f556df08bdd482db0fcdc0e48d5aa}
\pessHexLine{9439a61c3dfb7c825766c9789eb31ba52ffdc03742ab98b123569510ce8dd2d13ce70bb6e2b76c06130b6355c9dce499c28f462bcc6bfccf6465578481ab1a72c855b2c8ea145367b7f6552e31099616367e6cc10d3dabcc8489b511458691b92c04d739c62bc6572566d499a862eb28685be706516429c5f5a0aa6755c953f8258396d2dcc22f15b4351282abc6fcda88c775e13f4125e830a759f0d0b73eda}
\pessHexLine{476421707069e57d1b47078fa34895a260558a5f193b968b2f61187907512bf84ab895b7e0780ecb01da4a984495d62d2bbefe354c3233c1818a27879fd03f2f7d2790d90b7ee385f1b9f85ad33a5d3d4f618bc5b215b1d382f0d4e2ffc421b219495e9d0371364256463f03bed26aa1f98a10e3f48ba26b009ccf80c7dfafd8157bc17ecadefef1af7f8822b85869b16aa19bcc09faa3921d87516336caf0e9}
\pessHexLine{33094fb0b77ffa8b7fc67bcfbef94265ec6a1c31fc1b5df8572fc6f870115f03303f6787ec351b3d613f41b690675eca0c3874cb205730f2294086f94b0e602d6f30f3458cc43a648fd813f6f6cf7f6783739ba98cd5c55ce5596fd8891273384b0260de2f1494b8e419d0ba7708b0085cda2156b85a8905c727b146d2c22e599d9918d5a180bf4670749c9b84344e2a91cf49ff60756bc878ec2624a88bd655}
\pessHexLine{34ad5437f83ba15f5a2e96868d906d76b1311c311e475126e6cc56088af37b07a71f18bbfeb1521660aec6e8d882ff8e3061e2dbeffe61c33ad9c44d1b938bb7dffdd3292ea8743ba583ca336148435afdfee85a0723d87ffec646ddecf179123b2fdd38d5c734ccae7487d1e5f2b6a2327edc1a62f5b4667b19cefcd156578a05a534847c0acf8d80a072b92922e672116722cdabb8926f8437a68d6aebba75}
\pessHexLine{fc648c1f87f19389fd75386ef3d43a33716d842af08770ab77cb6728b15451e267ad741fbb179462000d2dd6fa24a41d0ab2566ccd6ed9b2c9df1939110352552cf4915e30245616cf2bd319534299210738cbe187a7bb87dcd2905b37c4c684b1eda074dc348c681787778f5b0758d6cac61c0973a039348672643b1c1da32db251e384d1bc2ed81bf6f417ec4dfc84120832ca7123415909875ec6a193d2f7}
\pessHexLine{600562b12c9b19733fe3d0cf3874416115e8110781411b7e656338657565fbeeb6b4a6a2d947a4304c19b57f282c030416ca7760db4628b11de2fbc5e861103c039560a3cdfcfcfccef4f41868fa5dec541b8ca78b79bf69fa995acc51ce737523b4c8b6e6925c3b19d3d1e449829fe7a89b556e34ab650ea4f5d3c5ebe4c66d5bd0c9718bf724555a03bd3f88c2e96b959fbf2799864aac163c0b890cce6a3b}
\pessHexLine{9cefd5ddb8fe2cb43d390e5e7615a8eb49b61e5386f801bcaae4a258a175bbecd2945de77884e60e6b9ac2bc27f943341d65f30c00c503141fcc85525ac330b9c150c81bd2739b3db4a4978ad4ed552192559d8784949646406aba044b17bb3d877e2b5dbf4da8ad5a85077b50725757a1a29a4088be61afb6a5d082891530c518d2de2bbf4bb3494b4b269d504cd8903b2756f9adf84cc0cfcd6f451aabf9b3}
\pessHexLine{c224d85e9c70da55f8a70b61ceaad9af123587072744bae395ca12718527494e05cbc945990663a3e746d714a389f5674c7f25d8934ddb2473799860dfa1505d5e3d17df6017c5aea6fd7c5bd2c74f10e1e38de47331783fea35ba0c8914322da4cdb9c9e273188742163bcd421a7c74985f10c8c340e06db8784e1a690f2ba01fa188b24ba447531a463721039ad27131a6348ab1b9a455d8a5cddf90d7940f}
\pessHexLine{3b4dea6165232b860c987884e103f100ac93a480f4d9e9d4af14f6f5095e01aba4e6b2abe9b4a9340497cbbb2b8db5dacec09f97a1acecda13f576331d5b1e96963b33f0723b031f1f1c90801b59d1eede36b94254f6bc435c0b7ddb9cc9d0e902159834afa932f9b7cdc147ccb0c70fe93ce395ac126e09ec47cfe60fb40f198dd29cf21acdeff4aa96d7441433b105eab804153b21dec646761ca558deedcc}
\pessHexLine{c38db2c9851d6f47fe40e5985cb72359c6343f208b9725101248211efcfb5f431dab32a274446e97397b3aba6d4a61a96da94043e2d60e5b0e693fcf6e29b344d56fc9c3a7058f1a9fbd33e9b73360b1cb5bca8b3ed54c340a8aa2b3b8c4fe97d0651a3c6fb9f5409f9d8939a6f9596e5e582b17a84f9b8d82e211c8003bd8c3c43a56dec3cef124d4916e2d916d2da17f3eecf771f43d54608f98379671c3cc}
\pessHexLine{52568d145bb102ff09c55150cc699788a4f8d21d9fdec1fb7dbe3cbc797df83d00bb1cc7866bd4d54e496f73c26f289ba79dd2dd583f6197d3bec7fc5f84dd2590bb13bffee039e070d4df826ce46a5b73b6516dcf759d145833d9a0599b4d8eb875a3aec7d5688801278efdee65be4960b8af5f7763bd4d04880d6f5381b65e32f620353617ff9dd27e673fa04b53c9f79072e503bcf775f0e69dc4ddabe5d8}
\pessHexLine{b4f742b2567aea8abb9ee7bbf6fceee0ff25d2e633ba62b8d7e6d435bd3d1df51aaffc61dc03cee8c269c0ce5b217fd4ff05375aae63ba10390f972603fdeada3196535bc6c555cd73baa7e8dd0db5d71c5dba823c68af5e9aab197b11423741152b1436bfe85ccc0a0d07faf6ee08afd04d64861796f01c840b1b90223de38b3ef911f6e201dde77f437c3a617a3ffe1308d00698faecc4d204bfcc3665405c}
\pessHexLine{36c8cd9ea181e9f8213b98cef5b8b70be82b36b93794c07fa7cdb11a4ab32c84ddba258d2a9ef06dabb2932079c7f748ee462d6d807ae62f235305d9b2b01769fe2ad1dd3536272ee1a6734268b609a5d53556b635dcdd48b270431733e62ff0606d1a6e0b7928da58408b126f09f1f47602081bbc270e6fb1ba5d4afcade99193f6d12ac9c320fa2021ae0ed1767d4ddbf507c23d1aa6f9edb146cfa94d03ff}
\pessHexLine{3fab0b7d64f46cbd664fd9ddd9dc24337c4f67d8eba8b30deec8f6e9ded4cf8d9c6a73b88d4ee2a858e223d1b98ae9eb0026b2ab7feabab0aee8c781af914c3f08d0136087ddef21e8dc45407e566462dd5f245c6ec7b6f39db8964a068e89580f07b67b021ebc743f006f79f1fb4571136a52b8d5cda3d8b7ae9d97ff7167aa9db81fe4dd6d809f381928040ee0933b969d0e20d79d1cf623f03d78977cd773}
\pessHexLine{ee9ce76051eea72da6bdb7f620cafed87eb739d3a290ba2835bba25e09343b540e6988e6d555fb4598aa4e533ab442cb44ef438840aa736c5ffd002d9a6ff6f8afca84efb16845d6b75f6761b35ca597208e82a74bf70d1d7f9800d2986a6ed2658feb356148e86b3fef9218f73eaade15a3dec1550b055ad27a9594716eedf0b2f66108f173e752373b0e8e2dd9c8bf38c9655952f1705fcf08f27b04ad0f77}
\pessHexLine{276ab25d321cd4db123e08f9ae3befd624da7d8cee4625da921f9e273355175df5a348e0ef812f1bfd17504b03041400000008000000210058e4540d1a0600003013000028000000757073747265616d2f504553532f4e61746976654e756d657269635363686564756c652e6c65616ecd57cd6e234510becf5314e2c00cf2cefec0c92288b5bd9110d96c881729dac8b2da336d4f2f3dd3939e9ec45e40e280}
\pessHexLine{d07245429cd05ef600cfc19be449a8eaee198f13c7c9c26151a2a4a7abba7ebefae9ea5ca5b5e44150d63329121079a9b481a327e3717cc88c38e78775ceb548c6aad609dfc6f675cd0a53e79e6fa096e324e34ee817a77c59aa8a4fc09fab7862842a82e0febd0fe04338d2aa640b54532ca0b0daa0b27a802f7952132b984cab7a91013fe77a058b9a57154fa14a1829789ee10996734858696a8d8454580d}
\pessHexLine{0c7945059a1b260adc66895695fdd68257313c96d2cbaa8069f44b5582f4f78015a9d7c58ce17969a02626839abc894c0b93e5dc903fd6da8f2ac839ab487f20d9450c6456a2f25272c3612e0a61f8bd4415462b09c800fcac66d2cb74b0314710e42f0f94160b51e05e5527091a09a5566a1e07f7ee074181ee5625438cb604a9455e95bc4090f05f0a03b1785672cd8cd295238c7851f181f08bc772a1ac4b}
\pessHexLine{0768018664c666428a0afd1b7a9b87e80b4bcc688dad0fba278c19f9aa9d704ffaa61073a5f3b1920866109c236a6c26397c97c319f4e1f2a7df7e80d343fe826b0567130853dcdc479372b8fcf957224710b28dbd174f550a675147d4091cc031f23c5f95fc631487bc0697703281d3114f444a6c4fcef03b8035f518a987aaa0d8aeec4797f578b2961f8e50f6b894c280d3147a13d0b444a51ca96ec39bfc}
\pessHexLine{36c2f0a882225f1b2b21e5f3368d42b78512b17478ba06333ed2bc6494bc072878e0c089a08f3603504cc267a52d85f004fefe1d4e507d7f0f893351a496bca55063cd2b91d69ce898fd3040c9f3ba00057b9f43ce4c92e1f202836e957c0f6836275289494c67e8db932a85f5a589d814d973a617dc10db082c0ece338dee63f62acdf3c6e969a2b4c69a7f67e7c38c960fe033b2dc21d1e048ee6ce81dc01e}
\pessHexLine{6c36219f967165f3327dec4e36585c39dcdf83d90a35e80b38f53a7ab01bd2d62d0b2d6403ca2f3d97dbc25ff99abc23043eea587e04844dacad291050684e27149639131279ec0ebad3875945db188ac21ea5a6b7b2ab9b218ce0e183479f22eeadb98e30ab3a416d68ef1a55b4a7dfba145907c3cc6e5ebefe71807f5ea39ede66b45b3baed94ade5d8977d3f79a808f771d6ee28dd5535b7b69d397021682}
\pessHexLine{90041e05933eb16b57082a72880cf7ad690019c36b20b3a9437e0c2024efe29ce7533a30adb89c431c471becc6f93bdcf0774832a83087900d4931c91b5e95a7e6535c53a60d1b99155ec1a00ab982d306aade1d51e9791170ad4ab7544736e891eb9999acf3c05f9cd3e6d2c446c9a5a14ad8a85e17d96dd7416c25b451b2a7a3a6ded7059930ba795b287256c6e834caa668c1e59b3fbfedc1b447b1ba7cf3}
\pessHexLine{171ef0f608b3da5a883993d29681e473f36581b4362f294b793ee374091dd8a23b891aafeeda8ef1b2f7a8a1036593ff1eceb54ae474fdd7f2c6899278d792b8750afa5e7c730984770635683bb8d4ddfe1eda3defb3d4f1c31eb4eb4751b7e63d6aeb9aff0fe8b521e878d411e764b8737b3e496f4ae9bb4b6ad2c9655396a049e1cde1897644644be979337ab7d9d943c5137f9e2ff16ebade4c3b9e4cf127}
\pessHexLine{bc566557235a326163faefed09380ebbbbc6c85dc3e6c6a46f27bf21d37a35c4b481afb82eb81ca91ca76f181b3b509a15ce967381a9e9af671240c3d56d33a9a33fa5870ad31dad6e088b6e9d2d773783bbcf9deede4a5d1b87973d780897bfbcc5b8bdc423e375efa3a5238dede7215d90d8d9666a79a44a74c2768fd40bdc2c93cd0633c26700c1843ab0d3acbfba2d27a1044f3285cf2c6443f3c690d1ef}
\pessHexLine{a1a7f7a19d75c363b1c828d192182f3fbec4ff525d8cc52b4ef2a8a1be42c41aa66c0b9febb35b9365b324c3ca8ecdb4bc2604574d4e3b0c6cce77fbca360b1d5aa248649df20375b18dc9d94c652b0a8b56e48a66573b7b7ff1bfbd4576a2d9b445b8f1b91ddf72b4e983ef29695cd7db9d3a1bbdf07f9f42cde3fcffd542c28c5ae0d98dccd93e929f2cc972df8f63be747eb8dd7d7ced081c27f25a1a8121}
\pessHexLine{48689e7237977d422ef17ca731e10574ce64cd314ccb1857d89bc8ee66a6734a1f59ebfe88e03e7c62c92d76bb9336da789d5d4d93499b56b717451badedc581a065fb37dd87dd9bee1f504b030414000000080000002100c437e6e6d1080000ff1e000026000000757073747265616d2f504553532f4e61746976654e756d65726963536f757263652e6c65616ec559cd72dcc611bee3293a950b360582948f}
\pessHexLine{b2e90a29511555c932233ae52aab982d2c30bb1809c0606780e5ae649d9272c9c7fc554e295f72489e20f7e44df824e99e1f60b08b252959b27990b0839e9eeeafbfeee91994226b0b1604753b2b780abcac856ce0fcece2227e9a347cc59e882463f271b56252b131b1dfb649d5b4e5d3b66492a70f44592769b35fdf374c8a676c5eb0b4e1a2da2ff7b8cad8fa77159f0b5906c1af9fb3752d14bb043b41d9}
\pessHexLine{f9c1e1c12f825f82990389e44d5eb2863456d0e40c2a6356528012ad4c51a4caa064896a25cb4025655df06a0145721504e792d5894c48af16e3c669a8bdf1192bc415b0354bdb86e91552f49817a8ac5b2a28346680e2bc5190162ca940b53385c8b018bec24908518b36e9e5e73847ebe6956a64abfd8282ab065ac554d0e4e8370154b092558d1655319c2d51016f3670852e6b43d0cc1517ad2a36687d52}
\pessHexLine{6c143988f2dae7c0fa4c2ac85be00a278815cb22408881a1ab1b4088b90672d132a5e7a33b2c0e02b2f91546ee705e240b905dfc94068a569ff12a410dbf49b2a44c647658e78962074c35bc34de5d09992972093d621c575ca38b84bd640b7c42bc142b914a3c45ef301419c1c20e154b649a5b942d4eb86aa04c4cd0ed048923e65d2c0a86834a14e8501c1c1c064195944c43efd3cbd2f54293220844cd30}
\pessHexLine{4429fe97c1295f7c5933d42da4322f2cc54f06d1b2833e699c5cb528d8d742bed4ab0e549c2759c6b2334d1f6f8631e3019769cb1b3778b64e31089dacd1f390558a9d72fb70522c84a6fc138ce8b914b364c6893994875523453158fc8b9e02675262d0edb8cdb20b8d5910ac308b9259c1e075094bb80fd77ffcdb1b78fe54672e2c2f21cc70f0119a50c2f5777fa6d7130893c1d8375f880c9613c45e5414}
\pessHexLine{93b6d10a3336b7c9c420ace1d428c7d92b7cbad0540d49496872f521475315c1b49cc0fffe0ea742149309dc0f00ffee280ef78f517cde56b086e3cfc1af695a432cdbcafc043228436691f690c8aee308e16e3da24908cd0a8d09d7f1bd088e2258c79f8cfa6b8bc8f9cfe1f63ecb8d8ba3a0d8421f5bb39f6da3e323b3da721ffdc72414c83017e5692aa4c44a31743ba7c723f80c4e27c692f7c0c1d1884c}
\pessHexLine{22dd2b3886e14e64722af68b772f7cff18661b430cb66e608d8f6d351745e614e380bc42d68f22e8dcba1c488db26a4a70e945738d1f4d5158cc7173c03afdbc0333c2bcf90b16bd36658f1ba615cf8b1ecf218b3e1eac5b6cf5d10def0aefc491c7c3d9823b547f33c656760ce37d24fd91608f252f1a853b2d5f41b874409b423786e6f5f77f30ef3e81df9bb9a7d4002c5d15e21596e58584b07b37cdbcf9}
\pessHexLine{b1da94e5981955d739fde4a572d8aee9f211fa9ef5a564439310a7d003cdfa041baa121b2a1130780dba7cec2b9dc6ed47d471fccc6e53d7f3ece3b9eeb2bc8f739fe1efe1b847174a5ca2fd3975631062a19e27856293f112285394528883ee29af7ff8178f6076fdc3bf8769d4ab8ff692c4d91ff5ab47a03dd7a84c93ba2e36e65f4abf3cc19e336747e8eb00a3f0687fb64dd0b523f202dfc7e401e5b053}
\pessHexLine{b5c67943b8c9159ae26170fddd5f516877dc2103d84fda965c48fdfbbfff41fbb0af825cff74ab71b2db99b345025ebd2058502c0c53cafe13b9a0562d8be7d8e1e793b89109b6d1e8bc466632503c43c53354ac0d23e59d06cdbb570e9d9d7a632941bc7c8514ebec656b3c7998e50932b43c9fddd9b311f3ef68ad9ea0f0a4e0265045cf11fa7c1691eb5b853a5f5f6e270555810f9014ba985052e8e3c9a3}
\pessHexLine{82d7787ea096dcbef89149415aa21b4b489f189d0591b66f3c3922cfbc1bf6292dfbd83b3e0e1a0351e3a3f7f6bdda83772ba778e6c3431b2e4ca0e1ef6f21761d1b5272a77933125bcd070aee6b478c7c5fd850d42f7ae6351e435f6ebd3651f6dbaa0e945b7baa0f84a39eb3132fe7192ee175b2ded932de9e6213e9ee5d995fe13cceeb151ded0dd5fdb0795133b563bbb37796e72e2cbb513413f7b4b03b}
\pessHexLine{f30751355347f645233b08b12f3b2817abb19471573883707b7c5038f8842e617edac4f12d88a9672e4ca9371739181974f426f668b989cf71ebe81df8fd31bc0fccae63b076760e16dac3773be743d17c6b494778dc342d86038105ab984c0afe8aeea7567d36545c6fa9a6d3f856b70704ba648814cff1953537cd936ac176fcd672e18dc94fadc8d4db24c72a549f3211ae7ae9a4f76c0de6d28a65109ec2}
\pessHexLine{8bfe0cf34eacf41dd90e052dc024c522e57a36c6e014bdf42fcb1e888cc10b8ccd4bd67801f25adfcecc9ea79eb9039eda12daf9454691ecce0580b56c57d2f76980ead414a229866004cab964cb9655e9661c4a7be9e5b4635f475e6c613b9d89b6caa8478bef7520f5a6798874abdd1591debcdb10d99574f94094ebde4623517113f2d31bda11e439cf5af635e38b5c9bed8c96f8d4c18463ff306085d76f}
\pessHexLine{ff843aafdfbea57656b126963a7f422ce62de6211ed24d963f4828c54dc334bcd4cc1e88a2d0fc8bcd0ee0c69d113b3e4f404ee0104697e8a33070c58fc468051df8a7ad1c426196967b03332eed82e3b59b03c168842b66ee54d7883bac75491f520ee04c7f05301f2770199b22f63380fe64603f10c4a03b2dba89075563e66b12f3b26419c76408e6092f10fd08140ae1d10ccde3b82054c2ff4663a29cd2}
\pessHexLine{5535ae19c3c1e17e32d10d770f3bee4ef4fbcbda74bb1673b787cea18f0a7d1730cdd26bb832b8229eb4a50a2ae5b6517525defc61a11795ee29eec101103965341e496f8a1225a3d07e7ea3a431618afa2bb6f04e9ae6f28d0e60a2fb6dbbb13db67523fb89b1c50693b3eecfb44baa9d5963e2b296fb8afb50ab6acb69c1a66486563c1943c15bc9ee864770fdfd3f6f81d154a07775e22e465bc447a3810e}
\pessHexLine{9950e8d5b104359b9ac5e4a6d004bbfc142475026fa8b0d3d996e8fd843e19d692af12f32150978b22b99ad2c1f1f509f2ef2bd4f2ab379d4238b9a4e66b69c97b42c5039febd8d2f21896f691f85dd3efadc6bcee9e96dd53be7d55dce7cb6de56a50a1c82403ce7671b29f74e31d41679c6e689cebfde159f4070af8ec5343885da6a2ba4857a9ee4af621d6e2e8561b22d7f6dcc2958055d9fe0f7fff0750}
\pessHexLine{4b030414000000080000002100e26a2ba4ea0a0000eb27000022000000757073747265616d2f504553532f4e61746976655068617365476174652e6c65616eb55a4b8fdcc611becfaf289f3254b8d4ae015fe4ac939122c9022c7b03c93190c580e8217b86ad25d9dc66731e6b18081c2370ae799c9d63f20b7cf74fd95f92ea07dfe40c57502441cb477775bdebabe2263c2c623a9b65c52a6601b024e342c2}
\pessHexLine{d5f3376fbc3f14249545f22ca6247dc6445030d95966572ce28df78ce3a394a632f75e1249737c90e6521481643c3db64d50ef29c9a9dee55dc524a00952f17ecfc886a7249ed93d248e8f1ef7554605915c4c5ddf626fd29ed73ca4b1872fb860324a4637bdaf40e5be2fc8811712b5bf427d4f5cfc866d52220b414f6ef83a6592884369cf53cbdf4825c5975c24246677349c26b53d6464f1d792c5de0b96}
\pessHexLine{5ef19df794a5b81077b27c36fbdd35dd673ca74bb0fe9253639f19cf680a79803f4278ca36a5b1714f4a129a67a864e3b35f12c9b6f42a4256142776677d78759964315bb38028fa30e4e9b39c4a9f67fa7d42f69f5322e48a1299c3c527e7eacf6c46562b41b76077c07c074fe0fe877f39f0e47206d0d634548ea335942867028f26993cc05cdbda9a3220294f91b118768e27b9656d367b7c76066f230a24}
\pessHexLine{9005be0c2cd98448c1f6c05290f83266123513ab9f32a667340d194961c745083159d138f7e0ecf10c0f08d0b70b4956318590ae61a5cdf0dad0fad6caf11dcc03bc2a05d8a15c2816805d367fcab9561892623115c657d4b2f137f73f7c6f94330f3ccbf9578204b10d2ead8e5729ca90092ab56d1c6f4b622f2f5666b966605c5f2be548cf6f0bb6f5f243924c5f391b55ca22cbe2c3119dccb7786f041c95}
\pessHexLine{bbd4dc8965a81aab5c2f29e23fd200e62dc3040e6c6733b433465bd2b2999fd3db368fe190e55ad4d0046a57e8c065fb45088fda0f02c5d8ea80248a74cde3b0f5169f8a1d5cb7bd5d51f68dc596b880eed16b616e65ab8ce9a3943e5536005fff9d6e58dfb1666b6b431beba4321e62b2a613d41adb563a336fc2d252e63680ad33ac33fddeaaac6b40b76d7cdffc589ad0d7291215498342a7a435db53bcdf}
\pessHexLine{52712873005619bce16b20551e48753a042ba44e043a03945a33efaf04df0892f886405373189578f305cb655f532fada24c48eee1802bc73d7bc0ffba8b5bcc803adb41a27bb8d47b01d81a6f2f7b67e492669a43cded5ee5c1142e00931d85f3ca0a11413d44ea36e0e9462cc406e6eb028b0a725d9737d43796952909d9137483875201979f69fe72984f77df83e39c90df27baf459a194928388a41bf4d8}
\pessHexLine{297a9b9c5c89f24794da18b1ab08ef86ca8788b577305d5b62f0307da0617d201222dc9c236e009e62209569a52cf815bf2e7ccee21515b2f7c6479e5dcdc19034be5ee682395bdf6006f2d97a8d3f962503265f4575d1458d6d192f726429137c8b28444b800025416f60410e7823ebea6cd56f6d88ff1002cd88c21cb20869eec20e9100a41c481832b506f708aa983580243a641cc9e11147c295f42ad3f4}
\pessHexLine{707ddf0c382566557234cf0d29cdd6b68a448c3aba9770681bba714a270fba107289278408d6dda18cb5acc29baa3c742c0b4d4a20f77ffda7f560cc3da8d598e4b9725ced3336be8cd7563255d1a9e80f6c3054c1374bcbd603bb1575ffcbcf08dfa4e0daf5d41f5b2e874f466f55871beb63a0670222530b0769a94213b5fdbddebeb436f0f52aba6c9b046b88aa412ededa8b3b2ab8b942f88ef8184b79e2}
\pessHexLine{ab65f4f657d5b384267e91b2ad8b22ff4350341b7d25356db18eeb9042a88f101f0bf215296276f6271b332e0418d508cd31c60a13fc2398f5ae0c7d346b274dd8048e50bd8dc5ab64c1d7af1b70f2a38faee7173a8abe775c38ff14ce5d38bb58e2934e9269d0c5fc6d2d6f745cbaac115e1df652f022539965599955028377f66ecd523fc036055307fce6d3cf1af7efd4bd5d650d725d474499c14a308547}
\pessHexLine{59633a46b90bdc926e5049a56237cafb31b311c8331a18d566d1417b1646b71cd36f89981a1986e1159ad9c45285a88c8e755f638ed65a5ac82975b4ec816a6bf672cc8e090acc31ee9309b655f29429b1dae787b6c1b6696bdef48f63762ce18555684546c3035c85055e410f7d8580a2092fce2e6a98575bf7846547e478cb6f68da13623ed0367abc12a3a9ef5a158e6e9a2c0918125eabbe1a1a78b7a536}
\pessHexLine{2a54734a2dbafa19c58c507b9586746f12d745b9fe84fa04df61928b8b246dc09d89662c1bc3d3bce029ceb49586170d4d2c64ef7b5b276776b4751c6e0c78818da9da0f4682cf7a4715a3cc79483f3dddb8e67a34248f593446eca8242e872cf8bc97221aafa70c4114cb1313858504398d11fb51d59f69499e4cc2f6bad972aa009ae22bf386a80d786b14e8781795cae1944e6b4ca1250838366d088e24d5}
\pessHexLine{dc9f3c46e12b84d268bec9e754988c2989faf5a9f1d4604ef4420fd797e54fabdb0448835b53f63634559d28a2f0d3bea4069eeda3555a2b53a6d58745d8c87d53158d6b9f7763d404cb87cd5b9d7cadf20345be4bfe3c29489ac36f55e2303aabdace4eccd588581f66134de9b7156cea668a902a3818fad835842349e204167ee0286d7fc472b5cbbcddf1e6f8adbb4373cbb04facbcaf4cf38d41b0b7629b}
\pessHexLine{e77a7269ccb0734e735065e8713a06f762f62b68dd3128758d51456eb7265b023305b58a9846c61fdaecc237f8ff220c05cd73cf0c630d27dff4dea2fab5cb69fcac8e41936e4decf0846e88952b62952bf48ac5d8f4b65730daf39746f180cb01b7aca2666f2366cc9a2638e66725863651d229eefbe18eefb545fdbdd9a0ad9cbd8ae8c2708dd50c8fd4d9d2da77cada1fc6e5e1dc69348aa39ac1744c9432}
\pessHexLine{6ad751c66c052f2e5b365bc8f943c208fbd3736be58f1da7d964eafc39ca974aaa2917899f2204bf6e9cd8c133d19d7a60884503e9a445d0b42a11e21add3f985433929b3eecd47cba979e6df14afb275e0cc4526fa8f29e4cb7a626cd4853d311ab1ad6988a8c4e8907a37c59578dfd2000b523e43a68cc91b5314f1a72403774ab3e868ef6832d34aad73ee3b90a3111a2cc1795a84da9dc81b6d1aff6b686}
\pessHexLine{06cf747b8a05564de34255ec31931a737155774d3ed5bd2d4a88afd2106bf2968a5c574d335599e524a1e5585c37c631f63b231df00d0b6e5624b8196884278dda8ef7cbd306b9ea834353b1f6c9e9ad9e95dda90dd99167c09eef219681115d556942436ef0313c32ecc534ddc8087edd708c861b77e8b930f07da9a28d25a1882553c327758a8fae60cac1f109bb11dfedfab7abc5b7fcf9568bca134d39ee}
\pessHexLine{21b1c6a8b35cfdff1fca76e7aba5b5757a41fc9b14a6ddb3e4c66798bdb96c279f340e727b84ddceacb36c74034efd756a005772d32ccdfa91facf6ad9b2dd547315f08b72d65ec5bbee07b057349fbd68aaaba8f9b28d018b6d6e8208bc39889f9988a68f754e785cd808a7e5805e4de6051215e85a288bfa46766be7522cc585edf17be994be81faead73ae0db051aeded21a38fbe836b8c098997b058d61e}
\pessHexLine{604cfbe0c032dbd49e0556f5bf8fe3f879a416bd40d17423f42a7da77e6902b31bb53412226e5a64ecf35aabc8e88f7f460c365213e6c707e673f57d4a21117dd0bee7cb8bc192389230905ab2a2a1d949d567d4b2b9683d9f6b7bbe8859664e6d7c6ead3cf24442e97c3076873eaeb81d5ce00e05fb72f49b463f5c5ad174677ff622a3f1c040d96a585f42c471983314eaeaf39a023f5693673d1d1f0c22ea}
\pessHexLine{3f2f3babd5c1af31e0fd8f7f4167a11add2a897ff919f84a1274dbfb9ffe836f3080ef7ffaaf3248d4c2b547989ee4614745d06b46c4a83cd4af10780342d4ab2df8f3211a7b6c80ba9946a0d8a6ab385401a4bff3fceddfe58721ed0b040a856eac2ed4d90dcad882e42cd46ce2a6e8d03ab67e39e0ee6ab5e126575f151bb08d22ee19fc5da8ff01504b030414000000080000002100b7c59a36290d0000b1}
\pessHexLine{30000024000000757073747265616d2f504553532f4e617469766553616d706c6572436f73742e6c65616eed5acb6ee4c615ddf7575490c5b0c7528f1e7e8ce76164248d63c91e5b19251b0f64a29aac6e96cc26a92229a92709901841e06c036419781320c917649f4f992fc9b9f5e0abc9962c7912c0880d5bcd62d5adfbbea76e719186652c46a3ac9cc632607291a5aa60c7cf4f4e269ff3425e88cfcb85}
\pessHexLine{503238494b1588e1695f0a95be14b35804854c93de7996105f64b1502f45ae29e6a3d1cf5e89ab2ccdc529b3ab724b64f460f327a39f32b3019bf342b0588473a1d82c55ac88040b522286f1c410e731cb89be4ce62c2ff81c82fd32aa56611b9e84b95e697667786632b9102a179b760844e21c837a1a0f8a92c7234d7306fac417bb4c553861cf942ca28528c0b0480a25052dca33f0ae578a852c0a11b2c4}
\pessHexLine{701f481594b2783c526961a8f42d8a65211484e0c93c167a9ffc3153955a5b93478e32745016e24116f15c3c2813fbec769cb0637ac1445ec885d999849e71a936a7b218cd45822dcdb812d82088cb5040be7dd081f8ec521689c8735885ab2002c311c7ae1ccf1957b54d26a3cd0723f0b410399689a66f5893efa779311ae5a2f0d34cefb7e0579f80683115bcc8d9f6c32dfaa733e1a5080e4456446c97de}
\pessHexLine{8dd24c242c0ff027647b72fe4546bca72a372f7e51f2a42817c7cab04624ec9071df7da3926a1e0f21e9f32b1194cdb9cfafe0967935dc22fd8c0cf31c3a0ec9c5ece0af120987c41e311cc94c1f7076f682cbc43deda52579e349c1a712865f1eab742661f66ae0634c938e62357a20a1e02288ea913dc59320da2b610628f8822bc9a7a0f3eb053b678fd89b3ffce5b7ecd5e73a42d9f929f3420c7e0cff5e}
\pessHexLine{b0377ffc33bd1e338fb7c6be7c9186ec7c0c73a6d69d34c150cc5856ebf6f9055c38675ec6f6cc3663f3873d7a3a6270a4505ced494c3867efe099b177d97de6198ff82ce5a150958a27d6571991f28c760ee442243999e57c0c6f8de1c221e3e389a05dc995260157a125bd737bd2852ad751f67428eea7a10005cdc678128b640e8f7ca7fd92080dbd6b2d1c8d10bda9128b5565fae2bcad4fcdc3aacec1af}
\pessHexLine{16e8698f9adfaaa2dfa6aa419b38cfa0bced9d5d78119b2ef12247116169122fd9ab15456cb04acbbe51ee2956a40b31e77dcefb1a21e0bcf6bcc767bdbe5a5689e535743deecad0b71d9235440e0663e5b07eef42114cfc864d8c9c827edae2746c479e7e34ec0d662dc968323ee636043e37af175c7d5dbddeeee3ba55eb9a7c9ff569cc6b4dd7ee7e36c62e19a9ab2bbe6514cacbcb451d063d3b568170d6}
\pessHexLine{0e853ee65c309cb1a7d68f3c72d233f2a33139d460f8bc8349f0e6a696cc22e77bb0b8b5cf19d5c148eb90a693f6b463beeae16883ad286563d5194e35b1bc0c02109711285aee1b0e7f53e29f49b82194eef30cb522b40350b21bb0a4593d33009c682c4c64dc58d578498ffae58a00355184cd04b5d427cd9c325eb0fbf6550224c60927597924e213a86e93112a5b089e970a855c231756658fb8ccdd3b24}
\pessHexLine{8fa20557580d5726a32f88660901159b9a5a9a1ad4962f80e15810f33cd798b0492dc04c80ac5ca39d3227a403e0b21a068d357510ac0680e6fde78041fb4417fee30166099b24ea07ff82c7926a2afc8b9cb39e8481560ed7af2907eef4062730e522ab38ea0fcaa120f12c5e698313ca3681d4397a6facc3c8a4e31e059c53609058d7135ac3fc3e25873ec8409203d49640c08785b5324dde1b0ce29b4964}
\pessHexLine{e419a2dc13fe3f8c02aaf4d6b419ca54cb6c5e443fcfd8937efeaabcd7b23b894e34defce96f4da59a6197bb344c8fde7cf37b1aa1085d943176f7e98f92f30805ed0e4a1d1b749447e925abb2ad6668d88ad3a529cde30677df0c73b76a97e80c100a8bd525526353231b033564a3a19eb5c820c7c9860ec2ced007222e786fbd9b97381c9cd8e94ccfb3f56e562604c95056b73490e95ac6953d97ff6632c1}
\pessHexLine{716f13b9b65069ec0ea93237c90c7911faaacfa0f6c4ba49c7533635581f62e0600780b0747911ab72cc806a3965437d3a5cc064d559312f0c799df59c87b6a5f7f504a7834fad168cbd237b48c6d8b7bfdbc3ffbe653d0a7195e12e414baef4a9db7526af4478c34dbb6e83ffee16c996151b891d4f21818ca29cef1b0dedc34ce644665fdf274db6423368e5412fa29f83d2b9edd96ac0d3c6efae499df5be}
\pessHexLine{6ee78c469c29f758b4d77837d3ef8cc23bafb234078b26cafb37b3b10cc7a358ce901b7cfcebc19143e83314e30635447a4fecc7625618fc36900fa3acc9acbc1aa431b47ed6e4c138c6500e7270f26efe33d69ad3b4ca6496c661c384a3164aaa5c0379025a236d1306abe38f622168c6c134dfb88543d4ce844dbe4ff222d215ead327c1a1f56b4c6849b51db346da10db426dc2c7809e0e6bdb11c2a6544c}
\pessHexLine{f21668769a9b6af70de8040aafa365e3ce8c826660a966799f45fb441f2bf6ab15ec55b47f3aaed73500791f7c7680b9857cdb561557d449d366f575e09b2af00c6111cba94edca01ea729707096c6cb245d481e3fd6b2169c1c8ed0ead7222ba88919cb0048188b22a190c379c222198622a1a6251eca2453e905c297e74b9830a50e254f12db77d489df9c4e51008fabcd9877d8ad77b025fbca1ccab777f0}
\pessHexLine{6bfb3d32ec2112eaeed6583f8f46999217d404ec6969f81a6abb6aa2006aafd8921db5eb09e217c3e4b17ab3ed87adcd8edcb425a62daf9fa6304d11766e361268d5ee969e66fd9ea6d08c2b0bb7977d4bfa843faa3cd62289aef83a6fb6057fcd602b5036a79c8ef8c8b6ecb5ad52fa5c80bfaa790830ac58f6ed223a87186a3ad21f6e7db0d394ced1f3cc9c01c2e39b0b895ca0e4947acaafe294ce5352e1}
\pessHexLine{d8560612e8e994adef05adeba86087813ee9a47dacaab1b4de9f9a2eb99fce7c7bead38d82c3b662790c1218fac1fb607506ecf3c45674385ea6a2b8032b835db35b70a23d471b9edeee7c30b631d33c81bab7d52224cce679d5e11c9ab3bddd74e4ef7d162652ef6f6d7de8ea8526b9432cef5edffba4c5dd1c7688a2f8f75be1c06c809e0b8518404e0786516b55a98f2a4464c3c6d5f8a3c7367caa9930cb}
\pessHexLine{23cc3273b595eaf2472586bb2e677ae903419db232a74b060226346400953d1c615f73f6327b83560b63d91d77ed96d06767db41a23d645edb058371ec6bc774f9aed925058d00f5692edad6d02cef504ef3dabd8f6ddd1ff9900a69f4ba62c0e4b15bfa57951ebb2a472209acabf8eb3cd1e0e1c19947d524a86e8e823d578f7b7cc02c7eda62c7ad5230738bbe3f046a7d63d44a334ae445277c078bdf35ee}
\pessHexLine{49a4ee6959e9d7a4501c30cbeb6302e4c899b57153db144c159efefd2f0b74bcde8b0dd7fdc519de907718740833f8d5bf369d9b4c6a581d9b0dab73803e1ff6c4fc4dbb6dcd42dbf0920ab31fd9c7daa08dadefd587a6759adb6ea8ce81c255c4e03705b7e44d0c106a649f0a91b9660080de5cf1050b5dc1c81930df34a55bf4cb88ae4a330433c2e13565126a268482fac1d090bd3ede74e5c7ec5da47ad6}
\pessHexLine{d7422522c6e43c5032ab60e37a20709814622ed4b3789eeaabf189a1725013199af2823e4228c91ffa4be4b4943106d84b7e695e1d1bb927c62d5686b59b60743f15b319c032c475af327de75b030ac3805fe30aba1fe53d37a491ed3fc80deb2b219315d8a85e6db127582d697e4697e68fa0d7ab930ca89ca892473ea191e3342b6373411d5a2227acd10a38a9aaca89db63a83be069e571b5877decd8a4a0}
\pessHexLine{1089c86b3d235f733ff00159289a88c33176b05b5c0aaa02b995ddbb8139bbb426951f92e26cc0e8cb646fbde55728b9f24f655797e8efb7be5a7bb066ed1a49dc7a0295eee69c28bdf9ee1fd748e2539364452f89b8f7e6bb7f0e009a8389e2a1bc624eff37ef8fad1ce1f480ce6d04182b30f4565a62d6bcd7f1e05269589da2477731ebdd8cfa364c6acb670f8a6e698210f54a234e772baa657437005013}
\pessHexLine{cab974cb2a18ced86db874f1ef2faa4997c8a3dd698d72144d9b058c2ef550c0e88f6dca57ccd178c7d49a5543a6f79c763b47ef3894c955562c53c37c557d5fd3918c5156453645f6749bda4f31b6ef4ac77ceed12653733eb87e0c5769ada9b0c9a0ed3ab077c578a69514c7a6308079ba30a55b02dd8a43ba1185345f8fa5335ddded6580fd66ce7c3127d4c6c87cfbe590829dd5bd899da645d4fc246d83}
\pessHexLine{a553612e2aa471d0d1547f8f740f3ae28a1ae0fa4662e583b2cdf3525f5c4030d3de3237b361f56159bc6c5d52586d746f6afe57d5bab756d3e30b3c9f60e1b595d7b2735e725508a5577dc5ded594fa378d8c6231f3025ea6afae185d2c9ce8359fe057ffbaff17f6ff4661f73a9eb992edee0ed4b4d3fdb5597df511f4e1ee87bb0fdfdb7aa81b402b0d3dbbe67e2791ea3686f3624c7cbfd1baf65e0a1e4f}
\pessHexLine{f2738584df7529f64033f263afea717571076a77b65c7db143e47aaf5bbbee6236f7ae815736c2cded4ba42f60bcd523cdb5d50c85ec07a3b453778e0292d6e5edeeb5e82a292284f45965449bef6ae55192bc2eccea9bfb56a0e8cbaa81abd92a426e84650dc22144e5073ca75b1dfae426cbe22571587536aaf6925f754cbd66a0ae89c6fbd707e0b819add7b26de46b36354ca3ca3e58e41738e45735b2d8}
\pessHexLine{93c71fb124550b1f58613c723d2cbf45aa713bd6616443f7b04849d402693c0185369ed2197e9e5a6aba1736120888810fc8ff03504b03041400000008000000210016aa3751240c0000ad26000025000000757073747265616d2f504553532f4e617469766553616d706c657253706163652e6c65616ebd5a5b6fdcc6157ee7af98a20fdd4de48da4246e21c76dbdb6d248895dd5db22400c75314bce2ec726}
\pessHexLine{391487b424b705fa5004e95b51a0cf79e943fb0bfade9fa25fd2efcc8d975d2a4a9cc6b0b4cbb99c39d7ef9c3354ae922613515436ab4cc64ce6a5aa6a7676bc58cc9ef15abe160b9e9799a81e2b5d8f2ffa84273ce7551245bf7c21ae4aa5c539738bb5886ba98a287aefde8fa21fb3e7a2d17c9509c663dac874ad2abe116cad2a56a782154d2e2a19f38c697b70141df338659732a953b61299ba64b1ca85}
\pessHexLine{66eb4ae58ce3a1882b5163a7e184556223752d2a260bfc5ef358ccd86f5311f14ad6692e6ab0b4ae782e301f674d0242b2c64f5136f51ee3c506aca9a6764f0913af45754d2796321309bb54d5ab6825eb0766d73ae31b263516329e2492e424c64b88cc21d70cd2ae332bbfd9496be34cf04224867a54a65c0b26742d736e56351a0c911ea09e06b4ea4b750f3b132f9d4ee5baee8ab610178d286ac9b3084a}
\pessHexLine{cb34e4070d434293941853b1a1bdc7b462a453b99676043288ca7cd346d64a94d08f798ef87a0dc61918136cd5d42c51ac5035cb9bac9665766d0e28057f45065b41db6aed2d0aede85974efbd282ac0802ec1e60e7f5ad07814a952144cc7f848d85c6e7e5d1243aad276e2370d2fea263f0363dc32ea8716aaa962f158567123ebb00e4610c9f195889beedae3ab58681d867ba41f91c18f8b5825b2d8f8c1}
\pessHexLine{df1512ee883332189f3db31ee9f87e2eb4395ab3a75c16fe69ae9a22714c2f6abe9299acafcf2ab586d3b4031f63ad04c530f044423d35bc3b8ccc2b5ec4e9bc4936a28e222deaa52a8d2c39bffa44f0aa5e090ec73b38dca77f8305cf45fc44940893f7692e7a0d9737a1f6879c5db02376f3977ffc89bd7826be10956217e76c9260f06389adece6cbbfd3f4944d786fec8ba72a6117530ade7b1445cc8a0b}
\pessHexLine{074cc4950f17f26c63661b3114143306fb2762cd32b5a1609e53b44c4acbc4d47eb0a387968e99bc60efba182ff1edc09e786c82af4cafb541844e085fca0ac7955963c317116078b1a7772330f0c113517936e69e91c94ad424f15ca9ac652b62ccfaea676657f09c99e7c4d0213213ab8f2788924293152ea6cc904c804c410c525c9d5602e0a46a176f214c65e521a1279fd76990a06c83604b8c0ee37003}
\pessHexLine{36e969fd82140dbeca29a6199bb815411fc42ad15af34c8be9cea9ba6ac4b4e3050e8cde902381af84f0445858dd836960440361592578726dc56b7d25092255011d47fc2318825cb6c5d2be1d261d279ab65eb4c56d80520bba01430d805b94840d5642cbc4e1a7b16de4138aa63c42000ef389eab525dac22ba4a9810816bd8722b35aa920762eb86e2a0197a9c7e5de6d4288e730ca8129a5835910e57323}
\pessHexLine{fa8440dbe9c36a612e0b8e40ca942ac17e43cbf59ecf1125854dc8047bf003b82481b80de70eb7508506fe4311c719f262615631ddac9150da0cbe96572078b07ff8c13d5ed7222feb4e62f1c70765409b75a5b2db5cfa90bdc326f319347208f9ef938d0f0ef0ab15130f7d2471d63fa304d53111b1a88a0e8a6978766cc55e09cc3ac3a71c4eed59cb3adc7676ece0f8a49df5880af6ffc8663676057d9505}
\pessHexLine{304d8b3337f2f0e75b81ed82ceeea4103b33fe8a95c378096e61d7a2007b15d6eef61fab96b666602224cb9abf4252e30420326f722a7090f4314469dffa365895d0a08e2b4a5a1d13266287363e43d48caae4c5f92d4cd20278ead111ce050d2c34983554be47275502b502133442db9ceb3f72fed8f10283adc6176c71d7af89129341394a1f0a760df65a0cb615ce6dbeda73e7366ce7f04923c388b1bbd0}
\pessHexLine{3c6a6548b9051ded24e485795e1310c387e1cab957ef3213cbceb97dd6cdc1236073f3d77f8e7927ad0159300ceaa848976cb97dfec060860f8ac85e06264377ddc4f3346e6dc3d7376bf36df549df56d764534e4539cea5cc669cb38de7ed701657f0922dddd0ae5e2cdb6593c1bae9ac4601a8c3782537a99d30147a11ee29ec36b257c5806038288abc957ce4ec360fcdee08666fa51076de3c66fd0f6c20}
\pessHexLine{60bf8318737a305321b3ef41514489723e7980c12399b654edd22d6c0abaec62944cdb9a841aca8cba56972281503615875244dbded665a03d87d4b63b8c3293afb3017491f43669634d614b4cdd969206f26cf1d3516b0b6e9613abe6397b7957749bf88aa4d72751ce8ba5a989e753c23f637263ef9ecfdc6df7a427e863b2f2cb69eb45634e7207e29d40e82880ece7dad99e2acc895d459108b4803cbe93}
\pessHexLine{1dee2e99f7e1a658ab2ce9d16ee9619e97d475a3ea9ba1c935ec998f758db9be2b6ec53331b3f4be0c756d83cb28ea743bbf61a5c8e04974f321ae609a18d5c2ca56992bea851193a694da3468bd99966f6c120d99c11359ae87ee3649097cf6d947a49f494ae32ff18022be81c79ff88d8f3905adb3082d3864bfef57895eb3298715534dcfa43e7d51d5a41a2db2b5a9b2ec7c41f3931da72c2b92876e0780}
\pessHexLine{1107617da92e3dc50cf470aaa53831840cc2d9853104d8c9bcf199f7a9b8755ec08a8c3468d1cb6e26e8354bfad21d4cd9c3718119f49d972874e1302fc027b9cab9192f54952f8b26370f15640ace93beb43e603c288dbd4380a9ea92bdb8f9f26fe0e5fc815b4c42e78d4152fb01a80497a49359d66914513f952abb2e544ea5a6f10bed2fb6daa6bee856daf6f6a82db7cba63e6b494c4eb66e100ef6a186}
\pessHexLine{c37da8e8801472f021350b2750c8fbfb53f31c4588a94aae809dec05416bc66485f2be89e52a13e7239dfeaa911906d8737e69a7ce2ab5417f3be31910146adb9a306d3f461f2b41fd900418f9a9d2dc4b8db4b2760d289ea02fda88ea51b651e61e60f64a5485c89e08d4dbd2def18c2c794a77b88db66aff9528086eda7b50af779427daa63dba26a1cb53442e5d5bc0d150f40a345045cd627ba51651c66b}
\pessHexLine{9b23adcc9d0a6c20dfd8e07f2544697b5d91cb9a482e168f6cef8d78bfce570aa0d08bf916ce966abd745c995ac35bd5c2536a548ca1b7b88331771906f810642e4d184f39f8d9b8a7f8f3dd9dd05b1c4ff725dff5742a876d894bb3873f2510ac30d66d70fd6cd8546341a71da679428d13d32a7b4c7558e137df0f279a92e0e85bde2c183a1fb8430e0f4372ec27418f73c3483e0968852a889dd29355861b}
\pessHexLine{f934c4f64067a736a83d4062273b30279c3a107589f4f40153b9d8f07625b61f61955d6ba8f501937710531540864613ea13d8d11065537cd8dc8873273a450ab06783164e4e102089e823ff683f48dbee1b795a2e1cebdd3da766a22f4906bab7746c87bba97677d82bb25db4dfb8a476fb9d9b8ddefecd5b20b16647e3371596c3fddd2c0e768d7399e388f1cee036dd0e779d76274fa9ed4fb31d0752c340}
\pessHexLine{7139d20cd3819f5218ec3e74b0cd665fb1968508455b9af9946b2a8ab6bcb36598e99468e12f96f86f03f7bfff6171ca8b8df87e80f25de7cb4b07588ef6d209479af1b9afab9fef898f8098776083f079c085b31255bb473f44e7190c3ef4e47e290e50301cb6f6eb0e85af6decb89ee3680c46cd9923aedd6b17b622a6c97cb93aacdc408fc0d15c7464b1d9bbdc7198e3ad333fd9c667da300d28dd47e44f}
\pessHexLine{1fb405ae835a62ebbc43715731174839cb0d44f0bd0a69d397b75347f2217ec042b5cebaaf935c016a3a136abbe986cff4329d5ad578d2e00db5ed68a2d0b9a304db487adf6b721bb256b1a9d33d93a77d31a5d6e6edd48e0bc65e6564abb865f776918cbefd722ea53776375ffd59ee319bc7d16785aa294c51efc43141a99dbaaf239480578b921721c03ea2913355369963c91159742e7ed24548ad0b7f86}
\pessHexLine{a92270ca57567b8b3815f4d7036c622a505ecd718e1b9bd10b2fa448187e62e5eb9e073e200b78361c4e71823be252903db5937d72879a78486b96045c81e29cd398f79893dbcbe72d4ae17614f58809fe6fb73fec7d72cbde5b24f1fba93af62f6d89d2cdd7fffa064950a86c4b332bc44f6ebefef7b0487b32ab7822af9857fcdd6e2d7695741333e021ab6d4793d08d466fa3cbb7d3e4ff438f165977d5e6}
\pessHexLine{3d4d509dde416bbb6bd57bfb4d99e102410f40f1db4271cfd877e1d207dd320f8b2ed10b0e97757256baea56209d4b268bb02d73343e30f5876d064399d96f3586bab8efa17cf218e0e7ff80a22d17cc550a8e408f684b6eb04db7575e20833cbbc561845fc0ad743e75575a5e83df5e24d31d59cdec6c5cbf5bdc0c62c4eac109665f532fabf00726a3d28543ed2bfbd9e1dbd231eff707645acec7b50cefef}
\pessHexLine{ed09ede1963b1abf08a4a9e1fc5c56dbbc4da308a973f4cf85fe07504b03041400000008000000210040eeef2d8a0400009f0c000025000000757073747265616d2f504553532f4e617469766553616d706c657254726163652e6c65616eb5564b8f1b4510becfaf28c4c546b34eb8262cc24e362212d92cda9590b2b246ed99b2a761a67bdc0fdbab243714c18d8738a25c38c0dff22fa1fa317eacc79b4484}
\pessHexLine{5b4f7755f557555f7d3db52c6c8549d2d849c573e0752395818bb3cbcbc139337c81e7b646c5f34b69558e5d6697c8545e5e2946c7c957d7b86aa4c631444b8db9e15224c9bd934f924fe1095f61716278fe031aa89169abb04661a0624b0d720aa64410fe6210e1665681667553a14a922b3a8dce4c14de38062940a1e6854590796e1570e14fc91361ca053708b8c2dc3a308364b840c5665cccbc5145a78a}
\pessHexLine{aec959d350a078012102aea15172419b38b764616400d8224b22326f6c35d94d6e805584d84e34b9b8cc141ac5517bc013c5445e422ea97e9a072c27f79244104cdd5005772b7f1962c7caca0605e85c3a84233e7bde106423950e078f51681cf1b8185633a9b829eb6f08d6b7960963eb2105e35302ed6e6d37cf56396a7dd6162649164c7136a9105ed6308707b0fef18fd7707d8e2f5049988fa157d0e613}
\pessHexLine{baa786f59bdfdc711f7a6c6fefc53359c0bc4f4949e112b5c6072c70dab6e83be4b3d20c0df446f07db884a2285a455fbff7273c384da045fa2cb6f991ac2aae5de1024bdafd10137a1da41d4c956f457e030530a03bfb405ca2464a22df6d5019c11638bb031b8102b80feb9fff3a4828c607b23f252a90a55ac2f52dabf4c372ca141281518f291aae586e5af78b9251cfa515851e1498cb62e31153c8203b}
\pessHexLine{9ea6b6f57e8ee58896f7e10b18b539f6d63ffd0a2a3d9e65df17e1f34db29a7401a4a86e3e56cea9c7f1ce7c299771acf59dfdcf72a91409d22683727450d5d6350cdf8e6fcdb4ce2acca4c0d6ff0e8ed3e4dd26f85e81c18d66ef79e3a7b117b9d58765890a09d232d059bad2d6cc90664858d244fb7abc02e1409c7e49a53f81773529ba68494aa89cd35d96cb3d02c94d6781c451938875a208f523c98b7e}
\pessHexLine{83ba5134331d84dbd6bd7f002b4439328d1d185d3c0fcff79df4c7dc3438a0dd4cfaaa8e1f822285efea515078df8151db9ed811a7633da2a4a507e1a97b165ca847aca1a6f5832055689e9275d4c423b60ed9faeddf04ce8aa9ac0ae8307b08e111587073b37efb0f85be50bcc6af992e0756f0a9545ebf69861bc5178c5eb07696e9b5c97065e0e590805c51da9fbdde540086a4d28d176fe73d74c443fa68}
\pessHexLine{069153a7308f4b9774e3be376d0e4d6e36abf966553a56aa697520289ee819f30f2aeed4b3434f265c14bec8dbfad3596f6a0575764bcc303ab1e383053dbb441738f52100ba067ceb18ddda7ce84127318ae5a26fbacad54dd2b224c8507afa75c83b89df7f41db6f8bdd0bfcdec287ee27ea76068701b693b8a3b21163ba6574da49a2740f6dfa5ea54c2991945ef4df49956d8e8f89ba29b4639633556424}
\pessHexLine{d1ef112a8c720a055f6438cf6a5b655c2c52ca00ddc781728d7d4837d3eb37bfb80b359a81f3a2d1f600fc8c536e3e9c5bd34fd50cdbb66dfaf33ffd38f4db8bba073fa277c273a099876a17f8a7921d358de1033d1bd7f68fc24457a8bdd07ee83f888b3b218e282e30e33097f368e6989a395b9f673c8e671517ccfda32609d28ff1b1dfde7f01504b0304140000000800000021004423152de8050000e011}
\pessHexLine{000029000000757073747265616d2f504553532f4e61746976655365617263685265666c656374696f6e2e6c65616ead574b6fdd4414defb571cc402dfd675d35058440aa26903eda60a4d91ae888235b1cfbd77883d76c6e39b7bb3e3a14aec908075372ce01720c4ae3fe5fe12ce3cfcbc4ed256444ae2b167cef9ce779e93e54995a2e715d559ca63e059914b054787c7c7e173a6f8129fb284654c26d7ef}
\pessHexLine{f80665fe026729c68ae7626cdf3132192f5e201709ae3ceff3135c157989a7e0f696eea877ffde07de8760c54225f82c971914120b2699de014c2490f0d9ac2af58a3e032e51aea16049820909d28a3cefe502dd33189de61c5725a8cb1c149bc3995e3089f401080c81e00ae25cc44ca1a0df84760826d79ec4392f15ca108e3a30aa124bc8051d8f55c552a8498202a5961dc2930624ae30ae14969e5a30d2}
\pessHexLine{c1655c7115802288c21a7a4504826c180c0c5afdbd6419b6b2dd51b2885091d52586f04c9b115b6ae6120d2a60690aa5222b4ab8e46a614431c1d2f515d9d5ea09bd7bf73d4f908eb26031765d5a3bac71aa971728e0ab8a0955658f32226cc663cb857bd9a5c7bd6a90bbf5715ec9181f5b33ac44abe8d05064f42c99e4ec2c45f0a7b0072fd705de99c0c9175c287a84e9a9e77141b689b876f0139ea1d044}
\pessHexLine{47c244229d7a6e1ffcc106984e606fdf03d8bcfed3af519bb869f487a581d8caa43005df690f636dcb743209057eb479fd97e72538b391b4079b9f7e27e136da0ef4abe129b80bbb1ec500e612338ae11ad41eecc2b756ca14f6610b33dc81875af2d99a90cb4b38d15b0328f2cb88b007adc6a89179aa77ce52878f95bc3cbca8f8925459ba0ff42b92bcf9f9472094e0b7081c43332e8e649ed04773325492}
\pessHexLine{0932895e3fcec55c829f74480dcb75964d5adb5a8dd195754807c314fc9d00762664ea4e63162b8a74ada184b852b42ea97890a1cda9600888c24050b2e6595129132ddad2ba5eecc1d7822b4a5ef07bf63adba42d43e077515923c077321a018e95c9983e5b9728520db33adf860a27d77d702c570256b0ff992b78470b56e297b43bb4b5e79161c5ef97e1b0ae022d34a01f5fcb5a6b594bf0c72c5b1398de}
\pessHexLine{7b58755ce64c89e25c4acaf85b4caa0d9f92b2fd8676bdaa1d4a68c893b07221eb0e0430b0a52e8d4dc00ef17061eadc3be1f11b4093b03effdec86a045b089d923ac25b12fc73542ec6271d34b6f6dd6085c3b760d41016e7b4b175692bf17adfeebb5d747098d2adf0c67cbbb0baaeb4ae31a91abdd5ba79f59b59ee7424816e97a59255ac72e9debcf99bca91224216ee45ad63a10fc6ba743c92f381b6ce}
\pessHexLine{669df78c3a1885fd892d3ca632441a4f641e83617539a55eccc59c54b418a405a1fd554bc615d361bd6da6151be1459815b2bbc17ad6edf26a740e1c711d1073a7fd808a174ccc9bb9655843ded1a1c36425fa2317b48bf360a0c452d142f05f204bc3f28206b04e24d8363531ff7e986cbefff7cd3f6dfeba00ad13a3d74c3a96f7769bb4a10657aa28abd2ce2a9fd163a02724ea4a54bee92bd5962c1baddb}
\pessHexLine{86e8ffab88f687d150d2d7da018342c967b00e77f5702428b031356562dc1de1836d87504f6274a65344b51d6f59416d6c9972a51f4de5af2362b456b5a9da47619252a7e7aacdd63647b52337af7ed9eac8d360980a5c7ca7195b628817118dae03afeb53c1b50cd74607ad3101e8761d66e75af2e14560e0d0581b51c1409d3a011ce4791a1a0e29fbdcfbcdab5f2526558ccf14ad6c09e864a9f93b1a43ed}
\pessHexLine{54fbfe91d4b611dff9c7ef749649c7d3adb6b7f3b775460bd17adece9a8eca411a2e7b235ff76e3068d5412fec8261e73cdd9210cd649e459d3b55d0eb65a3ec72aa329cae39d7d3d725afd3005bca9c8886afbd46e8f43dbaa436c99d1f61e4567b5a360e97283af33b89dea581fbd6992b447dee715e2a3bdedfb5b56534416e3b6cc77466b2efa07799c8d8aad33d4685178b754917b1d45e39da69b53f48}
\pessHexLine{b19ea9ef6cdd7ed33f3441e3a723b4e2a3b12cb1aaa3b3bca28bedde36fdfa2af2073cf8644773ef74dd8507facef4f1ce6034bad2eb9b88b6489cb24eedefa781d51cdc6c8dce9e3cc3396b8d6afdd498d3719d33e4d36d3b1e0e2e3be4db2845cfcc2b568579b473caadae76ba896ca47f375ddcff03504b0304140000000800000021006caf1641a1070000851b00002a000000757073747265616d2f5045}
\pessHexLine{53532f4e6174697665536d616c6c426f78457865637574696f6e2e6c65616edd594b6fdb4610bef3574cd143a8586662f7523871d0da4ed1a289e39a0902c4308415b9123725b9f492b4ac3c801e8a22bd16287a2a72e9a1fd1dfd27fe259dd95d3e2451f2234691360e2c8a9c9de7372f3a91611973c7c9ca612c021049265501070f7ddffb96ab94c7fbac10a7dc4f581cfb190b7817e5ae4cf05171a078a6}
\pessHexLine{64c0f35ca4e34eba98e1b380c5f6c06e240572b42428011eb3228ac5d0db6148e71d72169b4bc7f9e2889f6532e7c76019e73c28844c1de7cefa27cea7f034e21020db98179c84c63ce169c14348c842a6202713d687f20c868aa541e438fa88925a5d08c55814207218c9320d61388542732c35933c60695fdf89f9a840622d9ba9299e70d09212794f81a765c215a3030c79e468150ffbfa9aa52090934a59}
\pessHexLine{8c4ce358e4789ec4295e94e86792e8b4250652aa50a4c86c3d90d914942c0b91720fe00992a989c8b9d6e794a312394bf01b1bc69cf441964c10cb22c253e3084f6ae76aedc8fd302e31483c379a852ca310c3441429de46c73215443cf79cf53b8e9322eb9c026f42d882c38e3c7b78c683d24441663c855da6d474572a0e36c248e367313ad647ed045e4c0f941c09d4d3a0cb2f5489de53d5f73d99a0ea86}
\pessHexLine{d91e4f73be23ecc597f1582a5144c9233681afa74325c25a3a7c57b2b4289367a9184995f83246af38ce295342fbe4750227b005e73ffefa168ef6f90bae249c1c37cfdd109f7e85921238ffe917a2eb81cb66eebd782c4338c1db11d19ebffbe1651f36e0fce73f2084973dc709f9c804e02b298b4c61acc1dd37327be603b6b6e1f3db6eb2b6d1bbedeee36ff4ad4c09b2a5891cb16023c4c853a394a81420}
\pessHexLine{a9152b37a2cbbb701f22fd85b489ac1ea2e700fe3bda97294fb2620aeea11847053d41ea63708d9c2df03530f76a107b94b94c2162dc4772b2479990db5386a5bbc7e38235e6349e779f64e6539fc270e3b9bf7f83e65b0fe9b79149c28a20322ef29a0440cc45f8f00da02b386c3f8016be6a215e8e70a43285bc19445a31882c33703598fd8a446b6ab446bd0dbb7d03fc8ac6b3f01f603d111afaf5a13798}
\pessHexLine{b4984a19130ab5b15cb0a4603a6602fd8331b4c87e68731df5db9579d1d8f41c4da23b60f50c81a2e4d67c2bdd1af35821137033cc02c2b691e46df4e0e8d89202bc86a0aa9d4fb29cd4b0649b7da8d2fd90075832f4c3cddbc9da67f0d6a18a82d998b47035c06a8088fba8e1e5b6d26036e4a491116342e6596bb6359f95185b44998d640d8b6bc2cc622626c4401545136f57a4415c861ccd9e8543acbc8d}
\pessHexLine{3eac78baa9f3869a0240998e641cb66288f70246f53b0ad05b17e6143f432b576756858a2ecb07305896196a0247b338b68cfa17a68925ac20ae4671275a27527dff7fc1ea73b46587a68baa3ab92b6342e49a25f15b01c2b58dbba6adb4dbcdef37061fab2ccb329c701a2d2795318344a61241b2da98414dbf0c63bd16a69095872a1603168615420c8a9113de1bc8d100d54bf978a0745c5d9cd76c35c719}
\pessHexLine{636925c7b68cad1f91876d97db7b11c30610e919eb12d57d105ca2b407114bc7182df7837b45cfdbacc249c01eb47d818e0f07e425a3bd57e0589beb3078d64b7a56d5aeed4a2d33d57d84b935a4fbaaea665a21f338ca65a9026e06b01dfcf50e3a12a26f9d64f1c86817507a77f1d06b786bc7c865e0dab9b19a0f0ca997a16c930b3b3dd8d156934a951227258ddc5b35542aac6b74e756c62ecbc03d2144}
\pessHexLine{e1d018b652789e5b63a7e5f798b31c9b4833dd7a968458ce73b28f2a6606c5b6fdb79fc396a1b87cb1d20e33093b1b8f7fb12919842ea917faa742840d4ae5cd85fc9fcdfc7b56faf9fb3f295b5ee13e3020a67d9349e7efffea9acd474a26666385d77eb54eb864acbd1b82df9bef0fcecca877f9711967ce6f90c9628e059e48437e869fb19cf8e215d7851e2d212b2aa2a8838eac32b36c56a56153ef6656}
\pessHexLine{77cf12b4aa135be46799d964dfaeb97a1b0eb5b645a42d70c0ab7a020f3c428848b527669168e65b83dff9152b21c958b90cdc4256302f279ff4b40d1cc15b0fd18b2374adf1e6da46bf1eb53bc6e94b4aa5817b1136fabd03b87e535ae9d2ec8ebefe4a7ba28fa57628cf0e6456c6ba5120146e6af5d2fb8b812845bcf3258c870432e787656ae0e34344fff729962de057a134674e595cd6619a7378c7c662}
\pessHexLine{0521a23a97967a8c69ed2dda79f5ca72533e744d4cac3195a99d2bc5924d81ced398dfc9a2ae9134ca68d27e6b70b27e6a06e50be231d05e3e6e4a6e130ebc978b240399e26876b45c44bb9590db5bb337a9b8aa06b417032ab8aed16b1624bd3a8f2b960bfb664bffd52e45bab0368a0cd4af8feedf7ba04d1d50dcf4938e4cd32366198ef9f5a0b20013f3d2a64a200be105e32943ae96533d9d036b069ad7}
\pessHexLine{2fc03daa5b6b2d945eb4477495f0d65b924a773da146a8783a53be6bed2fd842e693b719fc6f2228c6692bf3f77923b0858825993abb2ab512f6f26979113afe13addc6c41ba74cd6fdf576fdfcd2860dc5cf31fde22018b856a32b3197fe0f0302f7d668258314334e7da83c4f27ed6353e5c6178e812076f69a66df9eb027775f6666bf572c5af55ae5658d8346ed27e78ab563f43d8b7a2b10d572a34a6f6}
\pessHexLine{025cb63dad82082d27323de5aa20a796fa2f3e1b4d4b6ad58967391b73fd7663a11335ad96b6065ab02951fb30ffb682aa4894e92bfa43984353d1ca3f9efc03504b030414000000080000002100e8d1febac8060000bf15000026000000757073747265616d2f504553532f4e6174697665536d616c6c426f7853706163652e6c65616ebd58cd6edb4610beeb29a6a748b6c3c4761b04495db4b26344686d38}
\pessHexLine{660b03311c6245aec44d482ebd5cda5682023d14457a2dd0732e3db44fd07b1fc54fd299dde58ffe1cb96e6b3b91c49df976767ebe99552aa332e19d4e5e0e1311824873a9341c3df37def906971c1fd9425495f5e3dbbe261a985cc3a9d2f4ff9552e0b7e064eabe0a15d7970ff13f80695204c5851889025a0d930e105b02c021612209c972cd3650a9752bd297216721849053ac6d73249269d5cf15cc990}
\pessHexLine{17058fa0a0ed61a85816c61edc7fd0e9642ce556ed662b65ce33d8654a4d76a5e2b02b5354d228e3e789d0e0a36102df4c8e941c8984c3f3c95089a8068017d6ccef3281e6a5be4c2eb8ea742e981274227897c2393c81eb1f7ffd1e4e0ff94bae249c9f35ebdd0857f74506295cfff40bc9f5a0cba69ebd3c90119ce3e39864afdffff07a0336e1fae7df2082d7bd4e075d8296a7305232dd8da50879600ffe}
\pessHexLine{ceaf76ee86f8ceaea1928f587b3cd10c864217a07828555458d95e07f0a71b17b254286cf6ebe37fef615ca2abfd30e6940960f4378c3080732e4bf3842b9ff6f66c10fb848f1185ae73d3619972254227ea610c4351901bfb3de89b3391499511e7255713b2dc06a5767a5f965954b83d76590e5df4f10ef92882d01359c4aff0359197be78cb9d8d5d077254a78dc8c66440ce143f113ade958536b6ce21f4}
\pessHexLine{bccd39d31aa739dc03ce8a52f126333c2742f6fda766b97d2acb429993cfb6d6d2f5eda9757862259a3c31b89855a10d67cf33b133de3587ad6c34c5b92fa5ce95c8347453f276dabba3f15ec434f30afcb0de98b803c3096e9b703dc0431cca8ca7b99e40f7588c63bdc88f46e7fac3ef6fb1b22aa17881dcf5873f2caea51ad2ba9bf9881633e4a99811161b69aebe2564577c956b6735f11d92a23014177a}
\pessHexLine{97b88bc8f6c45838bb8ccb1714675590ae26eafc33e1ae4d51644a3b033513993328581e47f3bc09470f650344445896e7c9a48548cee159544356bfb142617e85cea458201f78148f00fd1c6c103d78e8171645813211420d0a4707913ec2ce332cfe3557194f2a3993adb767f0fac13eba54700507e8a4636e1d6ca9c5624e9355255138ba73fb981c59d404663b85c35c76d282eb40e6a6a5a4ecea39674a}
\pessHexLine{0f39c30cd8fcec21fdcc081cf3708fe73a866d5aeb30ad9518969ac36922a99f0a855c548602037b06834cf331575f2563a930e152ef8df1e31e2f42252ce4129103eafb6531ddd06c53691a8f150d4c0f7699d1a5f49f6f6c5507131bb0e53a98a8788bd54b0fe173d416249f6351e2f3a109764645b5be89abf8f948e665c28ced918370ed8ef4e8ad6547bfc2f70ff0993fa7dc5dc139ae96d1446350cf53}
\pessHexLine{2c12570ef892534e17eeb4ff082e1229cf4c1b445739d2355dbf7b7358e6902a8e279adba3e2bebd3595bea15f3bafdcd60adcd81d02b9e023ca0192e1bc43327ecff235fad78e767bd6e750797baf61511f62fa3ba8ba9541668a08c04d2b9e46be2c6299a047edeeedec99b5deefb51b6185ba60c611595eea23994c32990aacb9ae7950cd3c188cee2616e79abf36bdb0befdb0f76aabe9755181e334c82c}
\pessHexLine{718def0e9123edf31bb49744ac331bf173d754ef163cb22624a43096780fa863b8387653ad19350a9e997eba62e88de34cdf44f53ba780031c10d854f0ea566b7aa763bea67ee71d1bc62c1bd3211a21ecb9c034423460e4fb96c8bae5ae01a68a4d135097701aa7674fa1cc4674884163d65390291f3796852c2f48cb36cb56c3b159eb6c365233e6d6feac7c5d63bac0ac3832cd466ce1e8ba5347db94d84d}
\pessHexLine{c0812c351ef6e3b8ade1aa36fdc5ad2e10d516779bd75772004678f9fd69965b06ed3c308ec35cb0039709786b1e3d5ef152f2ff1e151e7d4a4c4829dd501fb4cf633eb78fb4551fc9a7fa30d5605afa140c107d3228c93a336aa665828367402f76dc74d2b1df944875476ad7dcf66233214b44c688fd0c4753190e36c8a4b3068e24e7aedf37f096bb707556ed2c03ec252dc3dce4312af1de0c711f76be58}
\pessHexLine{9442aed0676ee2d3e5de3705dfaf6cb4c058329844d3378bc319560ee8a2b022353b847be8f1999b860d2741c787b5e07e25377b536905abb71069f3d1a214738c390d695670500e5db20706e0b1d35eebfaeb9b06633aa14cb0da0996f09186c744e03dbb569461488bf44a67ee2dc1df5af317e05b3cbca961da19526fd477f09fa3004cf4da5927edc2b0e0afb62a6004cde5a5418b782822de6b2aea64d9}
\pessHexLine{ee18b5935a6c68be0b58211eff3a67b4be1d70d8edca34d176c355ebd04b4865ae82f7a9804f689144cd84b901bbd59791d5cdce14b3678797e3320b2e58521ac41b6fc5b8fed79f8ec71a11b314a43293745b0e71ba08d428710e6eabcc5f9f6fa0207b8ce9bbf4a23bf2df504b030414000000080000002100031085b46a0700007018000024000000757073747265616d2f504553532f4e6174697665536d}
\pessHexLine{616c6c4275646765742e6c65616ed5585b8fdb44147ef7af383c61675b77b36c915a2882645b51a55b96350889d5361adb937884ed71c6f666c345e201a1f28ac423ea0b0ff0b7f69770ceccd88973d9ed52a8445b35f1f8cc776edf397326998ceb943b4e5187a98840648554159c3c0e02ff39abc4050f3296a68f2f79545742e6dbe4465ce53c1dcaac6051d54a0e649dc7a5630511038e5995a422f407ac}
\pessHexLine{14917fca596abe3acec767fcb290253f070b5ff2486b73eedd7d070839e51507c50bce2a1e43ae2d83924cbb1b2a964709cca5fa06440e55c2412a3115394bf1b9a82b282396721feede739c9c65bc443bf9868b833a9ef2ca7164c173dc811f310cc4f4b3822b5649559a1743a6d462281507ebef405e06452a2a082a160afcb23851722252be5c78226b25b842ff457eca4b7c8ab88d8ec67c5e675c892860}
\pessHexLine{e4a66a244a30c6593d435956b035231ae3f39ae5559d7d998b89545920d30b5468171f5f225ad96e581a7624301415c6ae5d19e85836a12879359685de93b1cb4f395355880928a17f7f9ffeac099cf2e888175502efd13be78229c1420cc47719cce0215cfdf4db0f70f69c7fcd9584d9f9f2bd1be3db2798ba0cae7efe95e43c705967edeb6319c30c9745b38cdf1303ea21a8cc7956540b704fc534a92006}
\pessHexLine{0189b7aaa2d21f0f214032f2f848687a31b5f04f90544c61aedd67727e84b441f7cc76cf71904b98ea0c585511fe5748b171489903770023abde01fce326266bb8669364b24969f30bad8391cac7173cd71a18b8363dddf49370244a0ae9c083015cfdf2078c1a1d1371c9e3ad2abec5a05aecd95e7f4fcbc316b98cb3b2469750d28abb989b473ab6af614fc79a59cdd502add95ef93e15644095b754a1030b}
\pessHexLine{2617060a1e6ab09500ebd82cc57404ac3b87d003176bbf562c7d5a7113d1212b50680f0e7a0112344a5a33fc523fd3fb0e2d3c44199141e1027113868d2489d08dbe36693b3c4a632c7da4d938e5e342ce618c7fdd7001314627e65e8b44b96ec4b33a2571f331a9c03de86d85f7c0b2a745c144ef04d905a1c9d12250a2b740280a84c9dfbf4d0e34216ad5cf88193ba3f0da99321c43d43a9fc834eef064d3}
\pessHexLine{7efb167170479ee209a044952ccbb88c124ea7dd6a1d8718257826b0b99abeb3abaaaf5efe88547cf912c2f2cedb28f11bf4fdcfeb7d35136b058f0959abf8b0f433a2c6a4469be0d147d0df3fd8dd0a9a58c02d3a82e7f9659d75fa82c8e35a1f1264d09c6804f03de42225034a9c6ae06cd58973fd3a92798926e20e91a09cb5c4544448d09b07c97ab71b2d4937d00d8674795ecb8cce625b1e4b3515a941}
\pessHexLine{ed3a5a434886646f83386c37c359323c27d88e9851b1216515e81599a78baeeb7774f9508ac6e4bf7dc478eac773f4197a1661a52631124a84354e7567a98c685453780ad791c0309cc3d3bce253ae3e49a792c433ff1b3d631ef13252c20c1c3b448e699ead4ba729866792c55c2d2910d622c505386573f30ac7b5a96299cfd222619bcb21aff4ea50f2c94444026ba87955b038c68eebc80cc7bfe56083d4}
\pessHexLine{693b8eb169dca1bb4b29df1c78125bf5e20e1ce862416e3695c7da57fbf0211186e40b1cea703da40194e544a4bd3ebec5e71359d4a9ae08882d44d0cc4a6e12b4675dd0e007c7341a6d6c765f230de40c9a8e266a833c5fb1585c2e5b06ce8c186d447f71a875ae9b874276807f0817d877a80a10b31768e94f7bdbdd99732adfd286f11fd9190b6c8abacf610e2c3ff598e95ecfac0da4a6a7e115058ea8fa}
\pessHexLine{6e6f4db3ff29cd768647b7b502155b27ae5efd79c3661c603601fc9cbf7bf5eaafd695885c891289d732383259c54fdc29f4dd2b8084fe1d774c5f1bc39b6d918fdd94d3672ae781f89693b564279d625dd1150d1bbb1aebdc4e39353b1b4a6c6c0317bd2879fe85eeb0ebe25b5c6afa9d3bad3130815506ae8e1e5374e3b36b7e95285e263499b826c2ab5c5dcf504054c12afcdd5b39e1dcc3de61ffc1fb0f}
\pessHexLine{0eee1f1ef6fafb2f0ef0ff8317fdfb8d241e73fa123b301713b6f7debe2de517fdf7dbc68a38fa3e5dcef0aeedaed7ccbdc06bcfb5b8ede2ce9b529676cfaed9bd83aace3ad567960d6fc6dadb71f66d32962cb3f74f6ddd6db8d82489a7780ce1f637e6a0051cd9e97c6d5cd4543b91e922c7430d0fe52ef796b71c7db5d8324edf5c8c26106ba5a5ddf36064cadbcc79891ef5b6dc52ec99aaa7065ad82005}
\pessHexLine{066fa0c33768ecf0fcbef7df611f58eceb7e076b909743f226b0c9788bdb069bae1f66bbfee5a71d77cbed18cd39b036de377411cd76f32b0f329f727923fd5b068666deb417b2ad7669814ea3015073388b51f798cfcc35105d3dd76fa284e553feef9adb34d7ebcba5db272d1af5697804630dc12f319534d64fd5276a6ae8734cdc79fbd61eebf3c3dd68ccd8167796bbd3b97c6ccdd55857f8ca65649393}
\pessHexLine{cd10670735c72433e17ab44fc26553a039efb687f375fd60e3b03cecb9ff09abb59ede6885de3af1e34cc6e38895e825719a1505de7dd04dbfc240d00a1672a4c5c77a5a45f39667f9ae63bb77c349ddb50360aad9671f0c1f93d058a0ef69e63d7cf8c147904b958df33af3ac4dc8e20ed4ca056e74e7e6eeaf457cf29f7ebc59792ae47ce5494ef0ebb955a1443e751c8e5cdaf1fbfadf504b030414000000}
\pessHexLine{080000002100b7e28d3ca20800002820000027000000757073747265616d2f504553532f4e6174697665536d616c6c457865637574696f6e2e6c65616ee5594b8fdcc611bef35754900b27a268af1c04c12632e21929898195e4686c18f06230e8217b866d936c2e9bdc476c03391886720d10e414f89243f20b72b7ffc9fe12577537c9e6631eebd8a74887e1a3baba9e5f7dcdcd645ca7dcf38a7a938a0844}
\pessHexLine{56c8b2820f9e2f97e14266058baa179ca9bae4f1f35b1ed59590f994ec4b56896bbe645991f2f2c39245fca8d442aaeaa8d0b238a8ca9ab88c12aeddb0122c4de105ab92546cc23953220a5f73969a4bcffbdd25bf2da4e22bb07a158fb45fde5b8f7fe6fd1c1a8721d77b8092751971d8ca349537f878730755c201f7ad590a9131016e449573a550192bd11ce5791f26edda4a449ff12a80ac515d7225e29a}
\pessHexLine{07b09155d2ac7d6cd65a691500cb63af5b227649bb0d57b0e1a9cc77504990395a13b3425bbb15b9a838244255b2bc0be1fd4ad16eda0eafe4912c63b4b9cef1b1f52f1265548b0af835cf69d78a6d528e6b58acc8028852a63070e8eb354b45cc74ac142f58c92a9ee21617f85bc2ae3676d1929217bc1224a880ebbae168657a076c4ba25b2652f429f41ebfe57939cbb8a234f7d29f610ebb8af364c17350}
\pessHexLine{11fec43017bb5705c7cd65a9cc8b052bcbbb852c39d88298cbdb6591a24fcf78aef85ce4e6e2bd74274b5125d905bb312bff54b3bcaab3e7b7111adfee072feb8c9722b245f8da864fc11fef36a5703ac1bb66a5d0e1fa3c832b3887fbaffefe255cbee49ff052c2d5aa7befc7f8f6f7684806f75fff8de466e0b3deb34f5ec818ae669e17f3adad81b9c034f973a378667ee0fc296090c254ee9e807ff62bf8}
\pessHexLine{05f874afaeb0f2e7f008ce66a823973955666d92491a9576e623c5769c547eda2935cfce9f7a009f77d97e5528daea09eaaf44c6b52957a8de866ca943b230b5138a3ce6b743917e14c302ab4f280aafb6f2d7b81dd81a7cae4bcf7ad68788902ec5162da2885bc11818f847779901b9f948ef0350244cf13f60a92ea8fad14ebf736bd6ddac7591d3a3476e12e65a0b96165aa71f0c6dd548153a02a7dbf8a5}
\pessHexLine{e721a060f9666e92d637b2fcac9f296d83ef269236418959a88527c357553c2b2a27705ae353843154a710314d675e3a6a0353125a69704c67a0ad1a0b59e0ca50c60a1eab8bc009f80ab5ca8cefd8fe52761ac34fe8f26df82d05f41cba46f65f15e6d736d7cc94792b1066e21621c51fcfafd0d88248413afd6d9d5bebe0e9bbdae34e07225136a9c2a23cea78afb2a1373a422c324850efe5ca56e744563b}
\pessHexLine{516ae87e85ac655d6144f686c0ad14ab0eb70bedaaa64e9a44e85676acb52b9a22296f9aea088691b376acfaa5d40f8d23c36f69541e89d49a5d23baef3abb47ce535dceb18be387faff71b7706f552f58d1f88f9aff396bc3c08a029d1b06a0b50525445e21ecdb3241afb16c393e8e129613e81eceb16961bbe7fd5fff05eb5ee83b4c6803b9ce64bc8e98aa8eb5e83a1defd75c0a75518d026ce6f10383ab}
\pessHexLine{11b0098516f9910072863b1f4e82b6777f024cd9dd7ff36f74addca60198dffb6ffee34c703fa1117dffe62f9f0670a6131023b0822f9a214d61e80292d88024d8c42f918161b0efc07fad495a0c029fbbd3df60d7392c919ef2f899d08493213ffba02422451074216f9e899d090c2d9f1ce236ad0f823ead151911eafdee1fd0dd356038cee446508710e449443bc85885ac5412f74c746abf809c3827be1a}
\pessHexLine{826081884f0042ef09ddec20d1d1b14b15e6043966b9d3500afb4e19a111798d469061890e0a60d84d30cc5b07176d644e03c6268c539a27917270d0080f2b7081d34abac849e1b576067d3c0f0e6fb72e39d27bae87639de381241e00f9409eb007cf08259ce115a693df6257d0434644bd4d68974ed32893f00d6bfaef4d64d02c3a9ec746d1fe741ea8f88f2d199a60c2c7609c08e03bc86297fa74d51966}
\pessHexLine{4e5b24d76b5b94b4beb4a21ad49406e8253263ece72bda1b39a271435b3b2ec553c7d4f16a74e6961b0f5ad0ee3f1e58090e5248b606d524fe0cc850d0e0f4a8c14f6b725f0b746af703cd2414fc0470d005aaddc1f71f94fb761dfcb02a700bd44945339aa4be1ef49f13eb767b236e4ff1edd3bd1c2b70a33ba2ef218be3f59ff1486aee8832e8db55abb8900a8febd7621f4a9fdce35dcd1f6873e308b39e}
\pessHexLine{b408e994b66328dabe825a897c37a0dd1a469d1e1b8e318358cdf381654622d98ebbf620f7f137427f4fa1cf28ca4a98264eeca79ef31fed58481484b66b36b8aa797987faf7d4a5d94397f4545d0eb5753eeccdaa153148dad7645f3d00c23a7608fd18ee21763abb0daffbf6bfa3d1a45f2103cea59363933b27bf3629fa0309553c31e1f5cc683cad231b3143267f63ed70bacd6e6a86e3b875da163be480}
\pessHexLine{833afe094dd6b9b90707c1164b93e5c943b4250b5801fe86eae002c1c6943c7d8df27166600dbe79031b3cb9dbf2a7170f62989a2f5cae020ccf7890d82ef828175b59664b99e2b92fa46f83345c4603e30b1a70e7da1a8b560e60fa472ad06f97e035391a663c5b2339526bc5d32d84210ea9903e5b32e4e770f6f6935fcec2e68b6f374bda9861c0343f5e40b220cf5af58ba17ab95de335d5e362d63bc75b}
\pessHexLine{552d611de4a0b3588fef512a9a535863d194dfa8b2d1d2315aebcd34d13ca6aee9566cce5a9f61e8614723457a3a8ba4e8605870bd48ba44ba1fa4ac2d2e756e52d2f26517ad4cf29a576dd6fa278300b70b8e78bf3ad42f86890eb2d5f0513a4e6d5498110a537dcc291e544dc8410e3037ac3d556713c5e18cb79fba3e1c8ed973b56fea460da9cdc152e8d198063ccde9fb401118e2ca594c9b4c64f86644}
\pessHexLine{87a7dbbe6bdc53dadfe4e90482dda96d490a964bce77385adaf54798d0dc8ca1d6db0a618fbcc530fc10607155e93f29f502d7764d67d3ba6147132ee8c893414e4fb25153ba451280b18d15da367b8b256d6edb80b9a4cea178599d3a77728b9796f2696726fac292b407f6c429ecadb7eeff91ca9d8e18c728dd09c87022adda071443d2d8167a431ce91f52bda15c8b24ae5c43d1fa07813dcddbf3d8a56f}
\pessHexLine{4d25ed079a11396bcd34fbff6f10a08d709737061d59ed714ce3febfc07e0f504b030414000000080000002100a20da56c2e0b00007723000027000000757073747265616d2f504553532f4e61746976655a65726f5265666c656374696f6e2e6c65616eb55a4b8fdcc611bef3575490cb30e6523b926c206baf91b522c90a046763e5050913828f9e61ef7248aad99c9dd541a7c040ae792047e79043f20b72}
\pessHexLine{4ffec9fe92545537c9e60cf725588660719aec7ad757d5d55a57595b08cfabdba49029c8755d290da74f5fbd0abf89b5dc88d33c6ec4f3588ba94f7e57a9ec44499daf8596e9afdab8d4eddaf37ef6466cebaa110bb07b1a916a59959ef7e0e047de8fe1a5d442c50594cc019aaa55a980b8cc6059c42b506259980d8de73d53e26d2bcaf472785fa5695b5f42550a486419ab4bb840394238019d2b210e64d9}
\pessHexLine{68d5320158ca12991dd0075eadaa958ad79056ebbad5a2818b5ce85c28dc166ba601b281b22adf095585f0eb1c654a758b82d20e59880c5668082864a3038fd8c759a644d3e08bd3b82de4c1eb80a544a2a8c446287a435f93d10ab116a5e67744dfd132f44e8a82f89ff3ee5a894ca6c42891ba815811b14657b81ca0d2b880eb8ad46eda5a2834b4645b85dec103cf2be3b568ea18ede938f13532fcb6e7e7}
\pessHexLine{79552d4ab0ee3a2956fd234a2997c49b4c67174f95a863355a7a5288b87c2255da4a6d688d03e1d41a7a3782bc46e8a8aa99d43ade7e2d62a51311a392f34f0fe93fcf8b93042d072fab158a51c04cc1115cfdf16f3e1c1dc33359c2ec21fc01940ffffb3b7c55550545d4013abeb011858a9fcb7275c466e660418fd2f3ba422f347255b27ee807b4610868b04c2ca18813e1f29a6df1a91301991d312fd2d9}
\pessHexLine{c4810a5f69f20feef804e6249b0770f5fdbfb6e13cdce0964f602697b00d1f12eb125864104523e0d00f20b9c4af01f218433fdf9262b44f362f35afab0b7853571751d3a6e982571af48a862f3eff12aab558c557dfffdbf3903006c4da881ec9f28c5cbb11aec1e0595b9af87a31bc36aa2ab6270ba264a9311a517a89a2216d7a3c0b20a5c7dcebe4dcd086b42a57ea44adc813ace8f05ed27bd96961d6ce}
\pessHexLine{68edac5b4b310a1a48580ff39cf27383b981615d5cc21b162e606387cb18ed1589b711a6b208e0eabbbf60fcb7a978a1f117065688b91751222d009337df2087b828a25585fb406372b0addc55c7ea12450309289d8dab506c35cc12bbcbe74fc516b31f3096337e4b9bd4b22074239117307601e7b46b7d6b69981d06c0caf8c8efb0b77b5cd7a8b2654d7e20d2148c68d7168d7353345222ccd1247f86afa4}
\pessHexLine{fead48c781b86c4b88e0f84bfb32ac969c389d3c5b7f881ec36b57f67d865626dc8c1a901657dffd159f8f5de53ac530480cfc560a7ffdf73f60022c679b1aad778356f5813fd872e17c3f58a9f34a1f8956475d7d43516018da90268b32dda58589a7b415c97195c0cab015d9c185cc740e4ec5688e189e03c0b21363de5d1a482f312c38973acce88a89ebf2d3618ddd3187c7c62561a3450db3906d832080}
\pessHexLine{8f7685b9a041e7ce1a4253596978484b199599c7beef9be0a85a8da5ab19a7791f0df4f498a0911ddec7c41011b34701721ffc6f9588c46684b5b3cd0d418614d9acb3ce02ca0f79ff061e6144bc7fff7e9618b4a4a2d08b813431743076fc215438f5df583a41673ea616c02f6bfb40de6fca0ac1b097db98214243dd14b646ccc91e2534148c84832230eb0c4ccf43d4fb3ec15d883d83466390224c1b2013}
\pessHexLine{a9cc04b1befad33f9c6c1874348093b01b54b5c6ed4da4449cc1dc8847be3963dfec19d415005f3ba29df9e1dc0f5742bf6c929fefbd7a48c21a0c9b1d769ea4df691e972bf1b14c8221463998782695f36431a88f0181f06a0b2905ed648c24834e442fe98d38ae1e266c1c028b2e964c19b10207a3f00ebaa21599f4b6c061f9459870a6acd0dba8d05c7e03eb5f5b83b82ed16384881018ad8875721919f1}
\pessHexLine{72546c8c8a0690fa12ba0fa4a8e1cc4561b26cb8ae95c54b36e4c6b601ac76beb8912685e16197f3f93b0aac1c03648205bef59d9248b2cfc6e251b2a290ac09bb02ab31fe3195592e9751298ca89b413ee3813cb7d642b39aefd15c018228eec7bfbac5a1bc3b765ef44d609d5f3694cc9433e34e703a80c7df3b213c37f8ffa2c4b0080057eb9cdb6d03ed84b07dcf7d608287dac300cb82391a2037ecf93a}
\pessHexLine{e417eb44641fd22d8ee453b65a732f8d2b4f896a86bd6b88879d8a30e511fc0466fdc9c3d1c70f63b90ad164451336f29df06f023a59f649ed26af4186aeef2f5785b0fd3c9fe9082e7ab0657defd1621afb382da629c75bb874fac59ac2ed3e1207b74aecf7a87c0fc29777227c6428effbcab1ca9cdcd595c87b380f8bec4e9b7d8bf4ae2bfa3e88dbd425361779edf7d48a51d3deb74adc1df0f23302898d}
\pessHexLine{5b2568b369b1f69a34a487c7cbaa34c7e7382904503a98607562e2251d7867bb39f07c2a05ac65a7153684a72b91e98674ac10bff79aa1e944c3638de322fcdf9d5d44473668cb655564634cba1d863e778e6c0441ce4c41aca5d6c838ee090c830984a35436827b553afdbf6d25021432c732d39f5c8726ae9b17dcd60bedfa84fb9099b5221978f7036a488d3bd919f489cd6ec6900fea82a68d96c48d6ca2}
\pessHexLine{d80c6d66bfa00f7f534aed5f1b009ce7033e04cc76e6fb43f4ab51f473a3c5f5f0362bbcc3decab431b65ffa3866bb856a07653f587db87f8d18b6b9e088df9df38029a489d9ef2b85adc20fd451a26da88354b683bc916b641a35b1d48b7e93f13b5227cfef1b8e2c1cd9fafe71abeb0f79f298eee16f8bc9a8efc7916ed791e3e3602c83f2b9c28e362e9b8e3f9fa9cc906007afecb03635b5116d4da35284}
\pessHexLine{c5a6c6ec5f4ae10e2e31280c56552a4e0bc1703551392c2917bf774686e193ee9b494c3f97e97912a7e7fd577dbe0d79341cfd611d6b25b76051a62acd94b02d0a48c998d0b489893178ba118a26cea92c0a9ab4925564e3757358d015901c345c9674f4257f057081be26a364b18e0f32518b32a3912fee921999906d32c26eb1152923fecee1db768c038277106e06de273c16997506ec01c66eeb3bb0cd80}
\pessHexLine{d193ef6794446c6c7792b3d9c56dfad9991a0faf4b599a59f684b95de2bb8d6387da84c45b42e26beb06c37e174ca4472f0a1e448c199f15b2ee4839a5ee16b21b4c8b699d9db32612a581df76f754d3f30d061afdd1c51e65f06f67688ba7a4a63fb2467151d8836a6c295a07e2e1482ca06d10a4b017e480ed144a2b040af439c548b5e480b5f9d82504cb7230dc267469754dd2a9b6bc4bb0ed2f0ec345f6}
\pessHexLine{ddbd03d12981c3d902a589d24a61bba3ef241549afeee245c787047db82fe8936dd1a3df206b64268dd154d4e2ea767f6696d28d820b5deefc865f1ec363a7e1bc65e8453b78e8450fcea88b4fab1115a228a9da321bb3bc4b01c32cf8277c3a6a7de71309de91625e2e3d6b42576f5345f08519b2f7c2121e604d2e573a9f9696e122345fb05c9f1d8e057b3c21d9c98be7a62c840efd1b74dfadbc7633a648}
\pessHexLine{735dc91dbac61571dc33ba72a667135a44d7d9c3e445243608979316e91327e46f9ea071c334c6de80c8ce1f8eadf3f0a7c3b5cd85831e3b65d0b06b163beedd758dda97d72db213e28e6bb011f1b3918453ee9b34e6871da70689bbe6a452728548548c2efb745573c546c024baeee520219058616f6e073ae34b1c26f241a7283c5d2a3e2776e73df7c2058ef932b0f79d99166e4dbf60aedbe8e6ed9a8bb3}
\pessHexLine{616072085fd8cb442605e6ea772375171153a299b1a69dd35299b2052b939b685d65b660d9f9aa992d1a88b2b771b49bbec59dd5322a30cecf4623c88ce2f8ccde7bdadbd90756cce30e6958baeed68ea8a1db728d7993d7d77280b11c79b6e86e7bd94da6c194bd7b0bf32f02862b792aa7853878db5228bce6abfb6b6a22d17b729f66d4bd6e7bd7adee8580770dab6f3f46097675d82dc3fda52f95e1a97b}
\pessHexLine{402bd57d4ab1e994ac36a624eff5652823c6fd3565d969ac2c99c07544d01bd69466fccd62044eaa06deb8b31d8af8def0ca0f06f11663c5c7a839c6e7b1557731da84b713031d8dc8f3b0f7bfe15f60fc1f504b0304140000000800000021004298b0952b0600002212000026000000757073747265616d2f504553532f4e6f726d616c697a656447656f6d65747269632e6c65616ecd58cd6ee44410befb29}
\pessHexLine{0a21247b33713239068260570bb765b5cb2d9ab53c76cdd891dd3dd8ed643280144508851b1c58a495d07240029e803bbcc93c0955d5fe9d9fec0a2eac148ddddd55f5f557bfde5cc755868eb3a8a6591a419a2f7461e0e9e3e7cffd4f51e7688a347a7c1966556852ad761d7b263b61f648e78b0c978ef3d1392e17bac409d4a74b8c44d8393a7cc779179e543992d630cbaea134e134439837a60ecb2a07ec}
\pessHexLine{ec390fb549e8942e30065c8691812faa5099d4a45842125e22285de4101ac87569402bf4e1f304d9a65631a42598049d1c43057ac6cfb0d05758942328427a2b6889b6e8292da052ac2bccd2151923203e3cd22a0a0d2a02a3e660aeb453e23c4765446d8133c20555495042207b97b8a49f7c9a2a413f8254455915b32ce60b43d7ada57de7f0c871f402159411fdc4f0309d7fb640c2a48bd271549863b908}
\pessHexLine{23b4143f6961b53ea133848d28af2c8331ce406ee9aee014d6dfdc7ae02a79fad1b30b707ae600b8ebbb1fe002d67777f049aa4a347e11aa39b1388215bc800b0f8e40ed525e2e304a67e436bed93d56fefea936c6675eb05e81b502e5ed526be942708dc8bf22854bb81ee8dad2ccd758fa637800d7fe78d488d2b907b0f44fe000dc311c82b1eff6d80919278f91bb72c113acb0d0bd5b9c36288fe18cfe08}
\pessHexLine{fd94bc45610ee7bc31190a6b06bc2d3b26d9f10ed9a17049914f0edfc920dd0c9a77b94fc31d697e83e3ac5d5230bd0ea2904332613d2c794cab7ffd49113da50c51ef0fb0c94ea5663a8bc5982098a598c5011fdbc02eb9f6658dfc6b701379bc79b9a23f587ff72b8c3702e2e6657383f6c47f012a099f2ce8b87b2c567ef6e00312b59c4b7d08721db35e034f42e3531d0af42c50681d9ed8fb155756eb48}
\pessHexLine{8a4710a79723a8cb972f2b94bf8f48c5444e878b05552a974e051906e96cb6bebd21109e7f22dbe4ce481e0002b9e17e473153ec2be682208b29aa33a49644832d25c16e2d14ddf5d51b26ed3f8bb33e6dd5b2f6763f558628b880e4a25d6222040515c549bb6aeb2c2db1068a75beaf6b79d14ae11c561e24ab162e07fd83d609c3a819548d60aa2b1553ecbf7d048911da7287e587ab893fee426a7df7dbbe}
\pessHexLine{5327db8167efb77efd7b0d3784f381601d16cc091577aede6fe242209343bd9100ee7225e1c87ffd474748c1162c11254be51bb97fdc944186aca818d39983ee145fb4a6e795b7bd3bb82635a4d21455442dc5660f2503f5cdcbd45cdbf72e0125ff5891cd419b85927cc9a4791fa68194c0b7cbb92e5b5f71b60e207b4d16c1a626975591a1308e83229d27541020ef55f1ba7104f7f4a50d6edb56b3974092}
\pessHexLine{da8ea0edb5dc83b31af4e69655d765a625ed69a1631f97c6e9115ba319c146e871a8d19d0705af647de4ce79f17131b7da4a1a6edc1d139abf9b9795654f20b379ad08d6f93df223d8b539503ae1a92b294569174a3cc0ed88267b91b6d0d7c5822cccc39a4a7b8285f33d27babe200f4d65bb9fcfa67bf46338af328ae19921cc2ac24c72ba4cf4553f1a6e399d7e211cdb41ce77f4bcbe754be73e083421fb}
\pessHexLine{2c681b4dfb56379991248dac90df476d157ed65b6d6a33d7ebf5b7df0f25fa63c56440a614a5fed04161b0c9f6e6817c70204676593791303b96969d2d37e9fa8d95679659c140030d36ed2da1bf77b47db09b800e7a326047bc7b245954e6cf4e452f6df78e5907ad90ebe65bfbf966cbed0d4a6d4ba57ed10b8db08e8da1c78417faa1e048f2a6c924e5ae01b9fe18c2b719b9c96e3a83a09766542da928d2}
\pessHexLine{907cccf18a5989822d43c375f94c3acc49bbb4e4a5d6e00a927627d6f42947f12175a829a349af8c26445dd296d1252c4594d028780f4e3a2cb522d965383d75031d5baa0f60dcaa6fd0b8ab11cd0b8ec122af3fb9028a49e5c418151832a94113a39232d2bb4c506236b3fd65a35511739e74355290c6d8eb360d2941a48b823e67f778a3c71df3bf5d839bf049555cc94731ad59ef331c6ad754e4837693ba}
\pessHexLine{2c5ca586ddf01551a0204de0ecc376846dacd9a42f17596a683c2d4584933fc14b546d3b1f0ed5f755c9b8ad69bdb243a65d8916cf52f7262e37a8f4fa256c678f1a962e94102673e478fb7bd68e98fd9ec0ea12fc5f41e7d1e85462b39ed46f2964b78361f8a5b8d71ff51535f7957fc5db817c97dec79d83344cecfd8f867f00504b030414000000080000002100f7de916142070000721a00002500000075}
\pessHexLine{7073747265616d2f504553532f4e756d65726963416e676c65426f756e64732e6c65616ec559cf6edc4418bfef537c9c5893cd26bb459588a844da72e805aa945b945a637bb2b6b0671c7b9cecb6a90488033c001724d40348c01320c4ad8f9227e1fb66fc6fbc5eef6e7a680f5dcf78beffbfefcf38890c8a988f4669e1c5910f5192ca4cc1f32f5fbc987e55243c8bfcaf539e31113c968508f2d1e88b73be}
\pessHexLine{4c65ce2fa024c9b9af222946a3a3c38fe0b98c574226118b411039533203a48680d3b6d0eb9b2850610e97f8a8420ecc57059e8f250b381d5ec43c9fc2e1d1682458c2f394f9dc52e8944e54eac8948b21755180cc780291b8e659ce5dd4c3f5e81d8c977002773ffeeac0d8d34fbfe053489bcb29ea3e455d4fbd1cee7efe03e6f0123c074e4680ffc6cbbbefff7bf7af334556cd5b387904de0a0f6437707e}
\pessHexLine{c614bd7551e8056ee5691c2937baccf1f9dd3fc097683148c1dd98bba9bcb9fbe13b5461852ef2a3803bed43e1b2b1e0aa902ae242d926ac5a46f8a51946cdd2144b4bb29028567d16fa8d8570042bdb40647fa04fb4cc0ca26b975fb9491193a513405b5c160464b2517f4caf48dd98830bae3355189a1cc65fa17fe815da8f3f68258cd7e3b3427bc295e3341e28528cad3e115ca3f1691db53a92a5fe2514}
\pessHexLine{5e5c152ce36752aaa926851496a5553ffdaead4a2d7b2a32c4285bf0697e9529d7c88c84e20bfce54bee1784761d564c1686718c5770fe4ca8a9cf72e5a24f9fe0ef04c846bd835e69ade4253e5e40914762a1958d28a2e8c8daac1e2d9e89802f6189ea1ec0acb65a1be068e86042462aba8ed4caa13c3c846f30af4aa50f234d8dcac63c41fc30d21fbee53ccd2152b9f12a7011a41229900ace8f27b38b11}
\pessHexLine{bf4647dd84f81f9d62d9a2206a88729085ca11a93a794908f20f20d7ce3eccd0db10c8844542e7b01d3b0cff82bb4a2accf7cdf13bd6a81b0822c6efcfe1f7483f7b9fd8fa52e42a2b7c3c6ef2b1f1b059b334c5b88f297288624ce62a8b9b8368d4f8b8b2ec738337c799ceb58d21bbe610928a9be25da601465d13e88c721319b8842318e7a1bc81ad58a9d237454f804cf882b5f2292f921a76afeb52f206}
\pessHexLine{5e3f359179631711cc99a74d01696dd555e3a0ae1af4828c1b5329c49a50c971633f41e5565629c03dad030a0b572dfd7c59615693370da5039d330d69163fd1e797d4093c9e75abc1a9692ca1cca25752100209290760bfc62aa422dfbc74faaae4583bd621081af6b3fbf3a8006ac0c068bd9e27e9660b9e89b45028a366e1edc8a2d2708d010b1a0e1534f6526017fa01e91f53d20c05aca77e23594b7e0f}
\pessHexLine{073b1eebf45e43cfb407db89a19522bef519b9768650f888906092ddd4646a0fa44bb56b0b766c9e8c7ab7a97bc378255ebf35e8831d8f37f5b05b4842d6386fa3126d0f6e55a1f7f080025ead00fa14096ec7f74fd9ba9168b1b765c655790638b3e6a116ab57d41898976353768514822f74e0621c53b34885ce853e542d9bf80b6eb49c7d705584f6695d18cb96e1a29c6a3ad03e35559613730d577b6220}
\pessHexLine{d4373928e65b599203b6b1949a657b44a2e9302f7c7f0234fa616d4fca31084e4530c52e9c496d106ad01edbb144b427de14bc5d6abf3502cf3aa33a4d0fcbe9bc3b1af7b60b16a7213385aaa91eed99b8db0e6c728fab5da8ed462068bdb1f921a37ac0be7bfb5759692a2f6fd2de8ca0d489599e4bbf3d8142dfd502bd8641f7ea5615d24628a6b389a619945a1bbdbfd07957e89c84ceefdefedd6042df10}
\pessHexLine{3f38264ed33493cb9eb0d6719d3bf0093ebca4870178ecc7c8464a44eb6e8e903b967475b4060ba698683b6d10e616385394339dd933c630371bf5ebcce635b38498b56e89e343b4b1be02e17fa41bcaaa9d342889422c649650b694c8a4f913ab29f19f40752fd797b089be82a3ec0bb40635d92fa98c42fd0047db76cc92612e493924879e8dffcc5734dc61ea60c7e8bd471994df8e9756f799e1b57e5e61}
\pessHexLine{fa76c8cb36dd830eea78fbdad2a5767996e92a35ee587fc6593cd5d1e157a4786d666b008c5b9c2b6f6b6bdd384a733f8cd42ba88d82e3b2c3b40594c75ff14c4e7046f3f49389705c8b511ac2d86dc9e784ba5d7c0187d092d0a851d6958defa8b3932224cb67c2e7f144cba63dd3054939552b570e8d47342c18c134a7d60314b551fbc65921deb157a3d6bcd0a99d3db0d95e334b173dc148a418371d4a73}
\pessHexLine{f92e2fdc9fa2ce9fadc1abbf665af87a5897c7dbc1fad821ea298536b5298cba42e50696b966b3561aed844ab715c79e72b88543a7205209d42cd63e33949ffd58753dee04144fb400bfb99e9c559f9bb0bcb55658085babb20a1216a90aea0054c2ec717314f04b039dc7f42da8dd70f58fbefdac772b5c3ce8424f9acfb3f76cddc11ebdfbded0dda7db374e498d22fb76f99d18aca9d0f34de15e9a6ce563}
\pessHexLine{e798bedc77c7af6adc083a4955579a4eca6dbab33c34178cdeb187ee28347f06adc4db7451d9ca674e7c9a112466d9822e740ff1d4c00037e81e80425cca38685ed797bad64771305fe01a77220e4ede43a6f90649b343d914e8278b16d8dfecbf276c50afd2a61e7bc8bfd5cca107267294bd21ea03da6fb433b776f4a8c231129bfe64f33f504b030414000000080000002100f9200b7705080000121e0000}
\pessHexLine{20000000757073747265616d2f504553532f4e756d65726963416e676c65732e6c65616ec5595b8b23c7157ed7af387953ef4abd23d90432782062b281107b497683fd30c84da95533ddd0b7e9ae9eedd92860421e92bcdb0f066330063b8f0e06bffb07ec8f985f92734e5577575fa4d1ec18e2f54aeaea73afef5caa364eb765242793acdc44a10f619ca5b9823f3d7ff5ca7d51c6320ffd57d7a5c8e5cb34}
\pessHexLine{550788cea330cbc2e46a8ce4cfa5485419bf4c9550619afc4efa29be2d427ae8d17f245410851b779588e8b6080bf75526fd5044bf2f139fc80bf72f79789526692c156a7557b9af044accc39bfb249d8bc82fa3b2703f9222f95844253afddb0b59a125720d86b990ac66327936ff15bc6473450422b98a640197690e2a90f83797729e1b77204ac556e633781daa00501eca0915c83c4f7317e6cf269344c4}
\pessHexLine{b2c8842f3b115bb1d0c924cd64d2a83ac7c844b2825e54e1500861853ca12ab7f243b484f6608256a6b98c4170783c9452f841a8dec0b4825b3885bb7f7ce5e0d7eea51491ab89a08239d8cfb73bb8fbd7b7b0a375fc7d7a069bdb0940206e2404c8fc612df413f27bd1e13d3d434a80c826f1d24b2f4992348fbd2ded971749cdb30d2f2f652e13158a4d243d2362cadae8bf3051790aca3cf901ee8684bbcf}
\pessHexLine{be60291db50a57d9e8e9c2386998f2d770a175b1664dbe362fb7054206d224baed53b3b1f2da139b6206f8c12ea44922afc83cd01b7013aa5ba796252be12bd8b2775e9a48e288e4dddf3f6386240a139153b82e8aeb5a925a3b7d6964361925d8aadaf4b05068cc0c486c5c463378f1825ff829ab5a43591054024d193111eeea6d0b879cc0e33132e1af150858c1db1f75a4fe06d3a02248547adb17685420}
\pessHexLine{7061c18f821e57f828f871a5033bc56438452173b3fcf647465505cf7891bec5cebce901489c20e5097c809cfc02ead03414ab9a62b58f826d3fe9c81f126579ba6ddc58c193466132200d89b0633c9ce1f713980a5c5839b83265098e117119ca68ebd14e4d346a5084060a2240ffe08d32d0c11d86292ef00ff20fa3e0cc38922db898c87284638edad9fe13069ac83244c5d4a00cb387f1d517ecb8cb3608}
\pessHexLine{6430116854b438f6b09a060a70eb7b3a7558e7c673daee365e3d3c6dd232d9d6786ac074003b70ca3e6b9c345586b152838482d98963f3a38e63df5cc44937967ba80487b093a7f4d5462492970a771c859804ad9c8e1c07233c996ce52504691ebe491325a23f2459a9a8b89e52e5dec8dce1407c49fe2c30825448741b858a596f64ae42ff7ec6ca5dc2a7b0eca98369c6649f3b7b58079ddb2db34ce690e1}
\pessHexLine{4ef48cae9c8e418f11dd75ca0816511608e3e63da22b77412966f99961fa3d6d6dcb6aa11ba98e96b924998b51316cdb2ac312511ded377ec8c215d83f0c233a6ef9d831f148d1f325169543f25b77597c937f21ad15de8d88b0747564eb626ec38ed3ec7d8cc56feafcd3293ec003dcfdf3bbb1556a0af4ce743acddddb72e61dac31679dd9badb5ef414ccba5c33cbf43508054f90d3c7f14fe5a5afd21c9f}
\pessHexLine{7efec9aef58377a3ad16013603fb71b97e08effae06b94d56ccc0d8d97a6303e645f68ac615ea8ea5186e0fb5eaf79faf43cc599d1f505b77a98fe919668e271dc38cbb1a053c5a6f12529630a60e09baadaeaf658d30ccccce9ea3734ef306371bd6e182d97b5503304195b1dcb759fa5c538ce1566d2d803ff63208a024598d054d3a8d2f35daf469889b646e79ed7f3fdf2a8f02c6bba4f91a91655c3f2bc}
\pessHexLine{71abcf6a97958121632fe747081dd8530320dd28f400eebefe1e7bfc0cf180880e7cfae52feebefe0fd175aa42a5a16086ae0305dc6cd66887e0710d55750178afa07e3f2043c9ce468ca4218167d8e21a8f6c43cd7504ce4677ae8e891e96cdac3c282c4d9a14e5c67ac289d9ae327532347ad6ad957ed7ca7e7d6b6c3cb8ad3d632f7af56ec83bd355645d8f9652e87c14cd82df26a89e67181554e3f07349}
\pessHexLine{90e0dfbebb4464f4ba862e4e26458bc7e4e8aed7fe4c3ccc3182714c5d61d7ed62e354870462de34d174d19467a6114dc7a0f1f4e06618b5d476f767feb8c11d2bc2b8b562719ccefd99adc146b1a625bb837472f8cd6897780fa5be3f3c02d9d5829030030fff3775c2aad456e482373dbe15c1e939719fd3c7f3217793f11d43d976b9255a7ddebe425a4f17275b1f79dc30e574a0dcd9fbbc6be78769dda9}
\pessHexLine{6838c794c5d19dc3e539aeca45d21df79df65817776586f13e99617cac4cb1688e370f87dfbea3aadf0a5dbca38815d5aa77b00875d6401eef9d4fc77bd91e33ce7df6e47ea54cf410c9f2ed0f48b1a7429ceda9100ff2a956adcb74abc8aac7b529ff255346abc459af4ae8fa70409dd5191a81830ef0f68719ab5ddb157f6a9fc2099808821abc7512621fd0f3488716f1863b35a05d6a5afbb288f2d288ee}
\pessHexLine{26c4ac4b86ae1aa95db24effe1903e7e36346da2392559159a5fb43bb033cc4feeadbe61333ff5fa63afb615874e84ed005471f1eb1e0e5189db4e40515b1eed5bda5178eb1dec22fc9dba5f5bc614a9d7d37eb9a96b1fff16db6df3007b22ad0db22f60c70d77ccba65c2a433b38d5cb6b60af590a3ac4b21b20fdb4facdf1413fb0ad764ac6635728c04b8fbf7371368ef832e702796f867619d5e28f77e09}
\pessHexLine{685aa7ff0e3269bd0fcc5fff9f80d9bd55008ec6bdc81cab767d60b605ef1786e1f17724fb113ae6c018ddc3ddb907d4c7e0d834963ce789e5c1eec2dc74bc477ab2b3e601c0d9722f3e87c9c4372a657299465bfb0a8c7ee28bac2c028f8e5f260a4590bed6d75f8f70763e25018fdd3c38abc5b1398fb0071e6f0b4636c792dede67c765b4b66f744ca9a34b6a7935b8186fc8703c39a9cdfb00967cf5dd5e}
\pessHexLine{e34b1c0246fe45f27f504b03041400000008000000210008e85871370600008118000028000000757073747265616d2f504553532f4e756d6572696341726974686d65746963436f73742e6c65616ebd584b8fdb3610beeb574cd18b9cc8deb5f3289a748ba641726c8324e825700dae44db2c244a2b525e6fd06351a0d702b9f4924b0fed317f243f627f4987a41ea444ed7af3e8251b4933df3cf8cd70c659}
\pessHexLine{9e54290d82a23a4d590c2c2bf252c2b3272f5ecc7ea8325ab2f811dfa45404c177afe8bec8055d422d2b682c59ce83e068fa45f0253cce85a4099092c96d46250a1465be294926609d974038492fd4db38e742122e11f2e5960ada89d13d8d2b49416e29089251288932405288491a57a97e12408496d8a1736b4693801488b06799f93c034445231597b4347f05080420a5ed5b5e50832e22603c4eab84f14d}
\pessHexLine{c05069836a59954a5660905ae428613b26f03f1844d239d541cce07b26a729ddd1144aba669c6694cb20ab84049224cc28a4174062ed904e885647bc7396c8ad78883131cc144b29243915c073092c4118b646bd60681515e5160808a60e08ce2acc6995c186483a0ba6474180921c23c73f09fab7f9512be625e69d6372454162ea1e749b1d759441206459c5b22a293cd107a36c86efdfc103787951d05b13}
\pessHexLine{38dfd2920680210bcc17be7fff0e9fbab4e09bcbdfde044142d76dd69ee5e798df70afbffd35312270f9fb9f9611fc8038bfc2319c7c0b976fff9947707cf9f65ffd8ec36d98e37b7c0048a944f6d01d3c38e919d803d712a8ad0466b58bb7601f698d99e525022af40049959734739156b566e771c88dd3caf7706075d2983ac1a79fd15d74edf4027d613ca974bd8039391dcd6b5ae62a48817507af1cb0a5}
\pessHexLine{1610551ca302dbb65239471eb9a218527ebe52a2c8e5ed722c122be4c3a3b1944e0e8da65ca737715ebb7c349dc2234819162d925c549929e7a6394486edaaeee579aee2d5c59d1595acbd8bb7a4dcd06406487d453852c6d8653658403764dbf1216cb3d01baaa9cf826df8908ce1743eb18430c4ccc7d87081fcd416273eeeded6e81d93154cf3746429d7e719690cf0b05dc3386f3494f3e6be53115db457}
\pessHexLine{9683b618baa9b1eaa16e332ff01f2a6604851ee9ce8d6eef6f52269d81681473583dda398b84368aafe2152f9b1c8e5989e029e382ca19f275552a345d854b6fe6ae2b3f7ff62cadcb3ffe86b93ae6d09004dbcbe2b0bcf1bccc561c2f072bea8fc950e7d4522bf194717db79a5e5f30a7ad38a5860e07a60c48af8ec239d2f89e2914f5fdd4f77d71e76b23a1ae85fb980bd2f06b0a77f1f174d69c1e71097d}
\pessHexLine{ea3ede71f85db096d7763bc438c6f95bb096bdcd1958b92b5834ac9a680462e97862f364e84d8f0f8baf46f8b0253b0adbb99b4307db4ab7115e5c23dce63e317558b065ababeefab9f6c8e74c2355a0d4317c3394c1862e704ada3169c4f38c6e48d0fcd5a45a93188717869783bf89bfb97664701a7807c71f2a85c6a55b60f5dceb678516c64b20cb88c5233eb362f914f7690b870423b243f78d04ddc731}
\pessHexLine{9e394e7f8eebdf7257bba64e575de529dd5bd3e1f3bae33c365fd4907a4a4bff15ee977508d117c9393de49e77fcb286ca3e1c2e0c3671fc63a67ba9dad0ceb53a16f9e0aee83b6771ac8f5134329fe6086dcb91df588f774eb4fdabf0232276087a5fcf409f21420ce5a1dd8cd426ccd56e8655f27fb055797d085d6dbfecb9d41cff189f95046e9a79d66b8c6364c795d6217bd81750eb36359746a88167ed}
\pessHexLine{8aa8a69e89f1a77e79c5a46ac49c5706ee8ab2b252b0da91b4a237a3585fae86e825b6ab34ef8488d2ed7010fa11f7939b8cbc96f968ccd655039d0bd0bfb4225f2f1a9f7f5b8b23e36f0409dbade8d90a9be28af15da47e4e59a1896ce93fa60f6a7ea327d278fb3ccfa576b615b3f70c521458e6deb3419f7f513f6dedf46f1be74ef20ca5a2511be6fb489c1fdcf606b1f6b782e38fdb0a2cfcebd702874a}
\pessHexLine{236d3df2ce19de6541eded28abaefd02cea0f4ed0dfe4475ab84eef9856a0577eb3705fb4997997acfda95e2f568d29560889b7fadd76dd9a5ea617ad3389b4c6a18cc408b6e1fcdebd6505ec941b76db41aec3b0bb3c6a06c376ed6e69dfed62a3a6f95da55d34593d6b6badcecd6f7699b7cfd75ac887a62be85a715196926c37a8fbab52b1a31b7f4c56357d141310d8ae558978be6cbbdd1ada9b7891976}
\pessHexLine{4ddc65c95fdcc60d24935ad91ac5c908a56ce403d2e916d360f7f2c53458be064263db97d1439ad7b565a60ef370af566d64559fdcd22510a9f2b75d74cb1be5c9553f33ff07504b0304140000000800000021003296ea6c14040000bc0b000022000000757073747265616d2f504553532f4e756d65726963436c697070696e672e6c65616ead56cd6edc3610bef329a637a9f5ae13a701daa0018a18c9a568}
\pessHexLine{90d839c5d8085c6ad6a223515a4ab4b56b04288aa2407b2cd01e0af452f41d7aefa3f8493a24f5bf6bc30dba971d0d67861fbff921b33c3629325698652a05c8acc87505af9e9f9ece5f9a0cb514c739ae56524854d53eabd786abca64a7b9d1028fa51646568c7d7d86759197b880c6a54451c95c317638fb044eb895790a255f61b50191caa290eafc00a412a9894904bc44bd01a34a230496e5ca90b5e029}
\pessHexLine{c2b9a1cf39cc0e19533cc3b2e002c7809b688ce505aa6eb3e33c2b52ac198b71052ad7d9e9da708d10d4f004c875893a24e9e687dfe1c953a8e70fe11d1cc167241d5989b12ac15c6336f08d2e796aa61118d02f186c50bba87f84f0141a0c73bf0a81f7af43bbe372439e25510b67bdf3013893838967c48b22dd2cc841bb831ece66f02641586aae4402b28418858c3106535a3273956e40b7ac732dab24c3}
\pessHexLine{4a0a47a3e5c36660ca84972c343922ac869b9ffe82cfe110be04e2449102d312618b3aef59b211a3656e54bcc3f077bf35bcb95deb90142ee411857cd45161d42a4f6317c71253a4b28ae4aa842b020f09a9fef91b127e89902414742fe13668e081369a36b8fd796761750115c95cf0b28aa8c0826facca9a87f3acd06e2ffbb33b44ca64c02beb76f3f39fcd02d65c5895fbd457c3fc45fbd387ebc8452bd7}
\pessHexLine{0b17cd6fa152a95c6e7c0432510acffb2a59f843b738265c932fb5181de9baa7fb035c6fddd1bf27a970d2af1f2048acf8c8d15384be5e93adcfccb64dc643a2ed28a4051ca6ac8619742681b369a97d47b148f639a55aaf3bb23dd1a5cdd2d4a3dbea8b416abcbd5514f9156524b27ff9ca4ab9a2fc2c377d2e28e68361ba3dec263153cbd1eece3a84a4603bc96583ac76f8d588879683c7b7627711791cbb}
\pessHexLine{921ab017c2b62b94d22c9d89a0b6c574d16fde5642cfdefaae226f6abc43f15f8bf0dee5e7c1582cb70c841e831b517775d688f721e5e59ab5b2acd0e24c7145fab59fdd3cb3b3c0c414af8067bea843b8ce60dd15784cd20ba920839b1f7ff1eb011fe9de7e9bc7b06e8aff3d2d358ad1dcf35371f71e9cf7102c821838bc0ffb76ec56dbf9777f981ecf5ea81398ceb21fa5fb10edccd5c14c8ef6c145ad73}
\pessHexLine{3d823b1e15f469571ec057f0cc431d1ee7ec25bea52b0068a6dd3f01a3538d47d10b7a5248d4cfed09ddd535177d0afc11e96034df3fedf04e86d77d48a296fcf88dda39b333d6c6a30fedf75d65d4306f51250d30e6bbb83339984c794a0c1195e0a2eb9504fd43e0154d14baf9a58a25bd9cc076a8c60b7a7f9192062257b454e13995b8a081401d5fd289db8740e19d774af6e4637beba2593ad979525ccc}
\pessHexLine{89702aa5b57f45ec2627f0167dd1ef796678bcb735daff83ba2fa0869d16e0c5dd4f176f3d7cbcf80bdca76b3a25daa0d1f496475adcfbbefd17504b030414000000080000002100e8c334ffbe0900006022000025000000757073747265616d2f504553532f4e756d65726963436f656666696369656e742e6c65616ec55a4b8fdcc611becfafa8dcc81577a45d183a4cbc86bd82954bb216d6397931213864}
\pessHexLine{cfb0b17ca949ae76bc11200886a19c1204880f0102e460c0671b027ccf0fd81fb1bf2455fd6293c319cdca5622019a61b3bababa1e5f3d467999b4199b4caa7691f118785e95a281679f7ff9e5f4bc6c8b8425bf6365ce1ac1e3319ab33667f8eabc2c9b7aecfdd3b2159c89cfafa2ac8d1a5e1693c9a717ecba2a6b36074d5fb358bd7978f81bf82c6eda2883853afbb0122ce635be8548f026454170c3b214}
\pessHexLine{a019435cb2e592c79c154d3d85c387934959b102ea183f1238e5ab2f2a26a2a614f564524439abab28663dd99f741cf4e6732969943d29f32a63d7934993b252b01cac34214f909c376bf05a10b08019dc7df30f1f6613c03f9e772c17fee5c39f6041ff0838005cc47f8ee021386f71fb03dc7e80140fe0c8f7e14472800dc2166627b058e3db34ba6290c65111b30cdf6f396c788e3c03d9c3916504205ec0}
\pessHexLine{c5ddb77f83aa7c11e66d164059b030e15701f0e22ac4d5b92463d751dc001284b4ac4ebe7bfd0a99ae716bcd1b7e85aaf0278a2131abdb380e24db284988491c65b1e415a208debd64f6475e696d80e0c5cab20dcd220aa1f5a36e8492cf2793842d21e12bde3cb33ee5559058d3d10771a8d0128ff14cebf79df34e05b9658d9bd0580e47c5e8b961e509fcf6d51f4a5c22bee8670bf4d41999d61b06d59429}
\pessHexLine{ee0cbc8170c8d257eee406d9344e2381e64086631b500831458e3e7e9f1e779e2b49432604868e7beb1b2df44bb838635f3151c2f3f9407e29c3ddabef484e2325a8fba2431dc25929f228e35fbb97ca5984da2516d3ba493e4b922728359127c808eefef2fd162fafac7366aca1b03a81cd4bda18a070a40878fc51c761a7d5b604e1627bd8554eb4d4086c113a54b6868b4530102c803a2d5f80ebd88fd127}
\pessHexLine{5134f4c8025514166d3e87b6361e0b63685281b7eb023e3cb69717e80d24dcb873849ddab5d5172074804a69ea76110a763587a851bc3aad924a1f996ba0ad36f5a503ad8b7dbbb920aa57df6d585e9bdda08fd4255c0cc8c2a8aab2f5dc326344bc3560ecbdb6c5c7c206830aa31177447993ad3e31803774c9502c33c50b5f65bc9039c9b72b1278c8aaf3df6acc2404c46d0842062f8d2bf8fd27df5ebaa6}
\pessHexLine{4ba70c83b7ef71d2dd0240c71b0bb8ba425fc22c26fd2550a1a1bd0d592aa8aa04e6fa588295c5bcdff3ba310075f7eddff5573cfacf703187934f083fe5d335cc66705dd312c2a9360afaeb35b2d37cf1a1f63bc8112c432b25a17e1dd25de10659f44e7d09376bbb74f7cd6b7cbe7dabccf0522936bd5eebf7584d8828c3d4f31abc655be0d96b92077d6bddf9d7dd9b1f3ab4ba467cb2ef6edffa748375ed}
\pessHexLine{80daba9e927c03f7c4b7bc20a10971e8fc176867a9868267742419463e7f1a97452d05919c214d599440da4448c75324b579565e80ce0a694ba04c2f331351d8fc48a94c4972a0a4a1b49bc91ca6984f8f88b1a73ca72c0ab68270e04c9691cdf62a515ad32c8d1ec372f9b4809bdc24819bdb1fe1f6277cfae3ba62072f51cdf8fd292f2097de71fb239eb4ea2ffda4fdff1c9771b75a931fcf4459217d4acc}
\pessHexLine{dfbc021ec03931e49207f78d150696451ab922255bfaeed3ca1f314fde19e76bca5fae75a80c41821143103f5da5f49fdd8aa72fd9549a1aaff30885429621fe956ec8e9cc14f894f6fbbe5b2e2acfb769d7d407c320c0a55e10e0b30902addd543e3fb27eec49981e03aecad07cb0e8d18c176db2c2243d838ff0d4eb7a9ab162d5a428118a2a996dd60e3da420e6fde81b61b47f384658792af616f76edfde}
\pessHexLine{2346a9e0604a8d74eaa62c924a27a647d6184c0758a2321a43e8efa545b3e5f62d31d7aa614e5561d32e560f33b2a69378fb42e01eaa66110c9076239f68668e1c85c950aee4c49f0db0ce14373ad3486751676aac3225bdaa1694e1f73b8f942c817fb60d6d47d384dce7b021f41bab0570bde155a6f39e0e340393dde1786d53dfa997c7d34644e814641615cd48e23b070a0dbdfa44cd7924dd3957a52db6}
\pessHexLine{b6422bd9efd803d907f0742ceccca2be31a76722f100c6628880035f69bdfa93812535adc63827f9ec30f1a467556970997b50532a4e8c91654d51d85ac4c137cc27b6adf0925eba50f817f5d674a7a160e5726beb4401da98068d902f975d18d8baa6e9650e09cce618c408d5b7342410a7360985e0c8e4d205ecee361b98eddea96b9594cc7b5f7170bd013a3abaa4f62a42d9e050fbc1dd9bbf5202ddbfd7}
\pessHexLine{eaaea76e7c9fbe6b54cbfd96cbe9b8f26d6d5543e3867d1baa66a4813a06c2e1cdfe69bc73cae1b86b8ee468e457c87ae3f7325a7c3f777bf7e6f737b3efa8577653835a4fbee04583decb55e189d1df080c9f52c8e7fffcac8b9f6d322880f6ded1c369710c4b6515dbceebe832dab197e827c477f6a1cd581fdac3a85e27d92fc71a55c06d71dcf1de4f3a56afdd738194f46b5aaff76a00dd78e8c02080a6}
\pessHexLine{0fd8ea9c0ed2dd734de9c33a50abb1b7404093b63350f901d0cc4be9e9120df56faa9015b86d8c7fa7cebc56615c377af134c8253218ec500eabe1034df22be0a08d0fb2de4ef102e03464781e0abec2e49e5ecef5aeb3a899c651dd486d06400354d44dcdb439a8614bd038822f68878a429700436e25408d12742842ca0df36d61a7cc188c0eb8ec48242e057a41232545fe5d2752566da66aa46ea2ee9d41}
\pessHexLine{35185c9f99201899c65242389b66e5ea588eaa4723b21a4ca9895fc754ee7059baec66ca0f302664e48439690ab50c9ecc0b67f0311e34d8b314650e648eac096935ac59b6f4314eba313909b0edc8914bbaaf3767e5bf743cee4cc177ea620fed2be45b495fea06eb3b186e9a6af7f5fd5e7be0fe52a047fa3a7ba02b1f8f8ee0899c9412d575896d367d8dcb3c27d0dd90c50f5cd25493a3baf5dcde458d0f}
\pessHexLine{5d67f2258112b677183c05fd56310e4bffa406f6798058877b58563305b43042eef5abe40723348ead54e5d7c5ae73f7ff4755eaaabe2b4bf741f67d4bcec59a029d6137a63208ea7e22ab065560f420f91d889d5e06aa4f9a2b0ee487bb205d532b700de8873f85ec45d43cc1cfc034c7232954252f62611c1dbbbb6eac1780fef570aa52bc62e80286d74df63085eb591e2e2c4d6bed8db5237b390f06b2bd}
\pessHexLine{891911faaae535bc4733428891a8022e42d979d326d470c2e9070c381335e41dd8551cd8c3fc71d7ebe2c28ad829c70aeaa5a77242f3319cfe4f82a4531709719f20195e7bdfa051e96db13132ea31d3683c9a508ff48489a891068b8a55e4f70be64de4d156d0b58abd752f8c48b3555ba7f2304da95a3b6b63ef545776f2c7dd9d40a315710f4d76ccbbd2f21763990f0f6d0d3a3c458fd7e7eecf6bb24a70}
\pessHexLine{47fcce54660c1874f78bd6d7adf56be909274ea7edf6c123b5c486a718c71aad15b6166f2838811215521b4d90b7e94be902239215c9d6ff51f15f504b030414000000080000002100ce91764f1a100000b344000027000000757073747265616d2f504553532f4e756d657269634f706572616e64426f756e64732e6c65616ecd1c5d8fdbc6f15dbf628bbe88179d1ce92e46eaf48afa2c070e90388693a71a}
\pessHexLine{6781125747c6fc3a923a4b8e03a44511a46d801605da8700451e1aa0ed2f288abee5a7dc2fe9ccec2eb94bee52bab393f4c12771b93b333b3b3bdf729205eb980f06f97a11474b1625795654ecd1fd8f3e1a3f5c27bc8896778ba80a135e45cb7b5959f54cfca8ca0aff9cb7667ce057611c2dc633bff2c78ffd6afc3e4f12bf1c0c7ef9846ff2ace4674c2e28f9b28ab27430b875f893c14fd9fd8dbfacd822}
\pessHexLine{5ba741c9b294a5028b1fb380a75912a53ee003381f879c153eae845779919d177e52b275c9995f2ca2aaf08bed615ef06554c2141853bb19335809b32486679ce7832af42b6d0a0bb39497d51de6b31210fb05cb722e70b1645d562ccd2ab6ccd22507d47eca7043294fabc88fe3ed20ced2f386325a990663761756240940d0b631c279212f181090c21f8e1b09d6b0ff6cc5aae7d9c08f0bee075b567018e5}
\pessHexLine{81c182118b4ac6cb522066abac400c79cc372ccf9ef3a21c0f0e6f0d0640400adb808f809d46e71fd24e8883a99ff032f797dc38ce0f05c1a7c49e01b08667054f981f0473c03e8f391b6ed896dd6157bffdda830f787a836dbd31bc6457bffb966de8db01dbd2e79d9301630fe1f8633ecf56f3e03260c3c516082ca32aba8caaadc786281d0a3c4e00f05e83b85c2f9c880f5f1db102df459cac6327e28357}
\pessHexLine{47acc0771107d1e51c8e58432e510f53faf617f816e2d737d9cf590a14014286d36ec153872aa4882db630a784abe9c3958ab7ec09e2e0177324224a2f470c29822f88f79e5f0adc403d50cdc2f40cae55949e131a8d2b1b45d0d7ded5affffbdd7f9a1d90fcd134ba65fa16164cdb040e6f6a8aa7ec295b68db79aa6f075fc2e203dab0dc50f19c3d41c21111a01c215edcd219bce3a446f01c7010ce427cac}
\pessHexLine{2a0658534dae2b3f9d57bc485e91dce1e1442d02ba814ea47f38a50378834d3c389ce64982ac77472098d823a0a4f907faea66cfa17fc95958a2189a2805b013048e53e9b4ebf9390eb64f65c3160685e1a69e9fe07cfd02b47089e3d10994c711825a025d48a700bc054835cc0061b6657b17db3cc15d8d4abc4c59c2cf7daf868c47d4f0b696166d11601ed29dace6a05649164a1eaf3cb8a4000574fc92f0}
\pessHexLine{cc4d51330ee0c002549e5b188cc1dea4a5c0816c8b89032032897c13e6c0dfd493584ee09f3825e4d9d5177f22c9051d78f60eda95f3824dde61055e39308a87ec51166f51ef839607cb7618f3f4bc0a850123b58f8643c8bb5f2c419ecfc12480de047b8b4668ccc00c18e2fe6a92aecc3efce1e51801decdc16cc1ad629bd67d6d643985c76923c5518a560eed69ca9e83d985a197ec052f3276f20b925cf6}
\pessHexLine{c485e68ce696ebe512d646212c20b29091ae2523f66e94961c957d322f903f735c7f460b35e1d46d5cef2ee5b9dfecd2d3e25ae40ca1ebf0eb60874e90207a44103834b4e938bcfc295c79cfabc9b88654d68a3ed285a91620aba4e491e2604b4a26475d0111a7e2d3a9b44476025c7dcb6347b00475419ac1bec0496cd4c1c2b56a7af4338fbded5c37b9ddd27a30d02707929206c0716bfdf1eee548120250}
\pessHexLine{d448f3acac5ab682e36c6954a02a3cee6aad218c1fb03dc8157e412d39c3e33d961199d2bdd13db2399bb715e7f0c821c36f777481a4a1a33427b795d6f451191daba7c50df467c057ec1e39deb3c677167aefb1f4d1ef09af191de0052f00e3ac9663f6a8c87241e9663c1162fbe5dfd90cfefe0346a6cd487327849b8fd4b04f85df6847f419fb74c6ee0b549f890b437ab74bed86cd900f5bebcb2dbbaf2e}
\pessHexLine{9c659f6dd448157a9bb8c9035a292f1cb0adac0a50ca59014fdffd5b1a948e730e27eeb5550d8cd3c985c023166ec713ef55404c11c4d4eb30145fffff3114a9b23254ea1472c73a0effde5c9450a63786326da04c6f44cbb445cb747a6328444b9fa069c1d83c5e261da03046c890ad4048af98ed0030457e74858c7c6414b35e21db5bc45a16710f7912046cc8c79e095ffb1a4e5307c18859117487c1c474}
\pessHexLine{3d2b23647400225f1abd291124eab71560404cd16631a654c0c12a94e7f4ba98bd378b0501b00a585cc82879b69f26dc57e287f8a5e0ab18e6d055f45e1b28d48c68d4b4a493b15bcd78c107bbfae2cff84947fb261ee984be0a8f141e1d6066e4ce0ed3f1ca474660e8014c22796c0ed4be9692060d19c370265315960b81c33d145c43f2ed501c222d25dab1e61d2d59d36cb666c47c01f38a6dd7e9653ab7}
\pessHexLine{6a7fa8e5d8b6bcb69402077889c7dea010f90a96eafedd5468036d7e3bb3e10a716b3876bf09a44c5c635877b6f374e5b667cc0818f18c67dd60b1e76c1d41cf91f77d9cba16e9e544e953e64e2ba97052cb2689bd38334a33c9e17da2ba2319c635a271a0536144759658aeed2c3bc412b613e67a6867a3041e8804f8b4b080b59deb11331e1e4a7beb9765b63c33b63d6f01f2f31cee5b8b7545741e56148a}
\pessHexLine{057c1905dcaba7a7316e054e1c427a5883474e31f9a20e1e0476f3457b50cc3cebd81f4d66e03b5fae49c47e40936f2db08c35b2c8fc8f0b5eaee34aa51adc37e926591537ee91e3ce8e24217b781888b1f70a9648b1e90d609069581be11c003f0dc70c73b79e0689631ed4b55626448d379a58eabe0d06d84174a97c989e6cf8d054d4382429a2f42717317a396863d8cd78150d5b27cacace234ae10ac918}
\pessHexLine{39a636c4c979b5feb2ea4ad36dc3f810ddb6b2efdafc0897e5719655a5714752f2dff6b916d73a06c934bde4d1ab374435011db265e817c07a5ebc97e6ebcad844ce2e4caf8c74bc2b3f06d3df60b78f55a64666762ebac14a8d711e214a81a7688cf28574bc2e7af8fbe688ed2003701778c3241575f2d3bddf9c30badc695998806f75ad61272b90064f255b9ad4d55e0cecdef9e692eb4ef84e684dcca269}
\pessHexLine{a0882a318237fa19cb9a982acac8f7cab4f72918b358d8ce510faf4b36b1ae4e583b097507ef89118268ba2e12ba2ee8e83aa7648c58bbee88d896c8017442b57c208d51f6532928c0d3c8bf0b81f24ef50b27ee709fb0b652d135e7846b74318eb373fcf2563bb98338b4c5f544517092ce388e9127eeae3575b07af5ad6f03ee499b1ab97888155baea27055e74075278baaf9bc65086107a296dc138ee331}
\pessHexLine{d312e62d3750cfbe4a4032052b9fa858d752917b6847577cbb43ed686c3c9aba35e68d74a5618b1a5004c9d328b3e8c20133334c438b551d3ad4baa034d436e7997bb3e015aa44e3ac6587f8e0a2b925e92a84efbf468d30add3551607eee934498bb2557485824494f7a416e6480ec8f75c14473fae8b9fcd89f8a4022351ffc49ea092f996f61be124e77575157457e2a75b2cb296e04cb3825fac7959f180}
\pessHexLine{698d4470b9c4b124d842b52e9928c71a5556eb89ec544d16ada437061c4d492bf469a8db9ef9f2a8adb1f0b13faeefbf5ec2a5dba525d5ab41bf9f20514ab85aa38235c6469167edbc85b0404d9f8388077ac9ab2ba91a9be011b8ab14eb4d18add22ac267d44381bc166ef85a4b0875b5e97c6f0af10f98ca9d690ef44b39e16fde4bb21b0ff046074695be4e816ec6007d0c2cbebb28c564cadd9992409ca2}
\pessHexLine{99122ea8fa1a0756b25bbe136d610e323f47d36cba2160d011cec61b97db24d1abb7128522a6c6f4d240fdd2d6b2b270ada664d88386d299462531de1fc1f646cc5f94ba57818fe062a5599af27336a4d2f250ee9240498b499e879c45afbdb386014c33b8702ee8abb51813065eb7dfabe3d2b5172d3a96aa1690f27ad1969e6c250171855e0fba4276f5f95fdb682efd78cdd906de28b1533236b14b992a8c}
\pessHexLine{ee21820517823d9e98a2ad9d67a3b586750513ceb1e07808e89074b3fb92624f39b4d4d5a4fcd327d6d9b58b5993162592b4e975498b92ef8d34218157dffcb3ad3c9083a83590a343b3f510e4210cc6134fdc82eec2a95808fbb52e9c7a57dffccbe269c80dba7da86188e30571ad76389cf2d5ef5929e19b7655d809b3af9cf3a29056143d27e08c6e61644f8352214f611ec29fc826393c40b09057bff9dc}
\pessHexLine{6c1471b48dacc5cd3108c943bfe4a259e731f76388ca64147d41bb115d7acacd2446105c30cdf3f7c859cf56b88eba2b04960a89a3499873a55082b9246c87a37a68669a7652ec19dd3c7b4da75062bd205a977ebae4f148108f830587c02f5c0bf388094e95ee6d0509a7e88639a2831bd968b0fcc2673ccdaa102231d0f2d458aee95a74eff4266bb68ad02bb57988636a41871d46b2d5bb8cce53f015e11d}
\pessHexLine{76663fe379c54a9ec3662ace564596509f5ee29fa751b50e6403badd6d9ccbae71dd67bcc63d8b79054ade7939841cd46a5cefc532794f4ea8dee8d237cb6516762d98eeb7a0138f9cb8e31e9c1f5e988da79d0050e906b36dacc77387054dc7e93ad1806af2436a13b6306ca94a4d13359aa37a1e2db9ec5ded8b0276b0c4917cc1794d797e44ae0b12ac4c8a2d3d3045574491073a1088bb296132eed7cc96}
\pessHexLine{c334296308e8462e2ba4cf11d6178566a286899123313835060df315a51566f99bd4d90bba53df7aae72b5eaed7ea19cf35b30aa7581eddb598f080139a6fa04f97dedf633addfaf4942b36ebeb2a64a52df69c32f506e9bf979bdc73ad8b86337238514f84db3d9299949db86ad8bb5cc1e75e65b737a84bc7d28575ffd7e232aa475676d7ef5d51f44c934ef3ad36dc799d0f3ce765dcd7e7b778d28b839d5}
\pessHexLine{1d2431648b40b44d4ee7a80747ac3b3835bd299910923ff9d109c660e7fd0822836b932d55febd8caf56d13282387fac100005a54eba6a48c0f40860ac2b866914770a861678a37d6a81755b119601c028011e6a3aa17c8d7960396674da5110e84e3f8e5e18e7f969a25c82cfd810439c77a39425aad3457a2bbe31feab0fb280cce53318560fd7e1a14648ce02e6b3679293e460a0024ff4fc6ceb68e796ad}
\pessHexLine{2d1be83ff2de744ad4e654c1a0dee2f0eacb3fb26804af23af4e4777b62e444a66fffa51a116c9e3a89a472b217b2c7c26ca4281d6a2d3d9c1596df0b45669f42a3555da285d392806a833805e53b9f7129414fa58989b3f6b4a537eab05bb06612ae556fd5a638f595ca9ab65368176b0d5538740feb09f209bc0636c25cd4f81ef0f6d65456ce83eaddb4a10cb43fb89757b96152a01bf3689a7d2249e1a02}
\pessHexLine{2a84b12ba4af5d401bb2902a5340addc11ccd1796b4b845a3a108875ea871a4d42de7e41da2d08c6ea5613827c65f5d8aed17c40e5193c0901af9357d2ee855159ebd85f0cbd80f656aed25e2cb71ec5c82a97c2bbe947ad121a1d851847f9eb6b06ed132d4094030d63c208d67ce6d25cfa445d5fe9cd9c94c491ba63af065cd11ed3f1022090144aa1e7de3dbee9cdfb440e3fdee3e2a94d4b8ad495fbe4e6}
\pessHexLine{57cec15581c0c5575d2a861dfd84e84241d8dcbbd90118ba55e51aac4a95193af4547d518af42dedd7a416d63441bc099cd8d9c3cb877584655259c331141a8aca6953523ebd412d9af4577bf53e76c45593962d7e737b29fa1888de5d8a3e362bd1d357a9444b3934d86916a9ebdfb5916876d3303fc8dd6ca76f9c37b29e2d7ef1669112fd3e5a133e0b6b826751e7679c299d852bd32f5edacbc77b6a8e6e}
\pessHexLine{21d9b6b05b43eea67b348e850dd3f49f09ba2fac9583cd0f8e7726b3dd8a5425b487935a199c1839d6d6528d200140f5ea58f3d13b72531398617a0ac6af0b61fe3572368b9d199b852d5fb368e76a16141873d8a4fbbfa2f81f504b0304140000000800000021001f2a394d15080000601800001f000000757073747265616d2f504553532f4e756d65726963526f6f74732e6c65616e9d18cb8edc5476efaf}
\pessHexLine{38b3b3d3d595eeea4c340a1422134da44890411d56b42ac6edbad536b2af5d7ea41ee948114248ec66332c4662c72720b1e703f888fe12ce39f7e16b97abc38014fadeebf37e9fca8b659b09cf2bdbeb2c8d21cdcba26ae08b7fbd7a357dd9e6a24ae357f83f518f015c464d5ac8287b56e46526b60390cfa326c9d2ebe95384d8d5693d7d558a388db2e7ad8c09af9e6abce9b3b48a33f174b97c964495e77d}
\pessHexLine{7a25b665518b056882b56004cf7b78fa3720a4b689ae330195e60f515956c536cdf95e435340930888e2a6a58fcb65daa46f04c4481ddf44554fe1f4a1e715a59050c7f86709ff4c6ffe5d0a245854b5e7c928177519c5a26788cba2686a8d36501dfab6f2966205a48414b24195c197f004eebefb6f00fe1e4f087d2daac09ee0c9dc03a8db1cfccfd2ba9916abe71256ad846f10e4792a41c2fc13143542a5}
\pessHexLine{fd737808fe37d33751365da13a45450c88faff02245f161ba4b707060802cf434b1495c85d7142fcd48aa342a128001ac45542c23e8039117acaf6c6075f81e1fb93395cef4809f43e1432dbc195833b51f442547102ac621e9521a93901130fd3186d19a2e53404c22a884e9e904d6088b1aa1372c5348eea265ca66f9c1bb2766e326a9ee1df859630ea4454ba4c00b143b10ef3360b538984109f2e13a017}
\pessHexLine{142d57277c5e405ba7f286c5f2d13b2c692b153e9dab48dea0ed8c03d1c4e43e6d2a788d8fecc1bef7be45ef49c75f48b0512a86a2aa8a0adeee61a320dfc1dbdf7fe1e34fefc04fc87977ef7fdce33f74cf39ba33d9a8a70d3dddfdf033cc02256dc27867fcf6fb2f042934329c8285e62f3638543c30cc6b7439c2d15f037bc18f0f8008eb1048e5b2658fe2874dda24f8740b7b51151cc46c7d3620a034fc}
\pessHexLine{ad6ee31861d3040198591261ba26628d22105394e584f452accd6dcea0ac564fb200a5d920c85e4be6b36e3a42a1329eab3670852c160ec312f9617ab16103473bc4a468c838e4eebe7d0f3e1292459587b2cd9565312e632d4fc898689f11b1c86a279d2dad70f48e5c9826d62b648564424b703e6afe07d6c527d6ff8aaaeb50e315f51f69cd5c38b40727d46ed153c2efbc4be2cfc8f08eaf950df72a5708}
\pessHexLine{f923b8890b7953f5885c383e1be0224e48ce474499a532aa285a3c59c8b82bf2544acb24aa31a1b6c6359c0544c77410cc63f0cde505d9756b92aacb28a612666959c749daec0966e7507cffa362b345cba9d3ce04f92dbded6ead2d5bb92ab2a582f26cb82291a3f26c297a8f7edd75d17c1fcc83ee654c6114312036e781e3743233d5adbabdb6056c0277dfffc7e54431a73ccfee83f383b34e1b95346ee0}
\pessHexLine{182afc42a45e70092d569782cabeaea2c3ba6bb01498128e4e9acc3a8caeeb5e99753e0e781072a8d293bd3e076d091a174ee14b1a04dcf100a98a1abe2e4f1e3ffaba9b20be8c7619d6581c0ef21a22b9840856e91607838b195eb80cf3d040d168e708ecb6b086ca16ca5e37cf44a34a4789a1fff811bea8d63c68a9fed904cad436d407480e9bc3f9633cad0374e7c5ac0b60cb5877843e7b3f59736dff18}
\pessHexLine{11f142ef1547efdaa9e13a9366489e4d5aa69ae59a224737fd4e416610e834d011ca03c8cc24ce6b8431d176a832bd440a94de7d47538ddf5758a3ec0f339c623cb2b9b6bea4527d6688a0cabaaa882d0a1ee6c532a4b68f8016a56294caadeec7902a8b24b545a5865cf2787325b16015b9b8e904126848525ceba71d24edf73a8fb24cb5979ef1a4aab383d7c78f9c0c66e928787403c2b8a713c650bf0f8d}
\pessHexLine{dc86e206569e32a572756b62e074c435b72cdab92389210e51a335e2675bb93be298be44fe18d1bf3b446deb9d9b8824ed56455bb99fcfdcefb81c38df1afa840c4de3f447a2ecd4e006e6608b23950fc28c23190bac584489ded4c84737b43772242116ac7933ae35c5f96d64acc6feb44a6a4744aac83a3332d1e7b9950e5c5035476c8252dc80ffd24eb0eaa1ea053ef1aa8289ce4c4758f23efea5c5276d}
\pessHexLine{768364d1c9a684c1e28882f834fea2ddd3d5ca0c381f420fa6331515c61268cba4d80ca5831ea98535973bb50e4ca65bc5d5be6b340b33327629b7d7a3abdb12cd0cec568ed1aee1d412c27be2ac353a7751c0a4cb5f7c33294cb5733c8dff4aaee849dd5daaac49660769d20ca744bf87389831702df3fbf7a351cf34e9b112188c68db7b431dab100972b0a2904f50a383e839d3ea8c184e89c44eb8985906}
\pessHexLine{31421c6946830d94a6e20bd7504e7259d4c1c678b00abbb3cfcc4d588cc0088da3f11558d9d609370a7730d276e1eeda1f03b58073705aefd13eb81e8e6ec3410df758334ff507342d30339900c9fd27a415dcb38663f1e870f021b91daad7458b331316c3114218a1f713ba75268d7f9c8da65adf425c73fe0a273b7233d87d9db043d10be49f2fe3dc38d697830afdff14f745bf9c74fc9c4a6fbff60bf5ec}
\pessHexLine{be128f52990ade6dbf67a3e388997eba9cee177eb318c4c4ce6ec2760fbe7fe63ccc15de68edc63aacf02a9d4e478a80bb445329435ded996a9db9d06aad976b25e391383be1d5f582c363bc76f5966b65655597899f7efeed57651cb6c2c2aaa5a63acac1695345b2b689d3a1199062e3c87a7cfa76aa80347ccc926df7bb0f3bbb1c77761782e6da2dec87fb49dd2cf5cfb9ddaaa2d794b76b757a07572fc5}
\pessHexLine{57f4abd07aa1e6f2af3e2f96bd65851ea61d298c99632b0affd869dae6711329dde93a5ca52c154c4a966a4ab945758f7294c66d1cba1b058287a0b7f51fcad9abf64ed033874199b71d6f3e248433289278495f4812854d6afddc35f217b2ff0be74411d1b7704f5b0da2a9761e77bf7cc52a1e06bf64f47bca68ef70d7f844d8b9ccf30416fdc39fcbff00504b030414000000080000002100bc3453c5d110}
\pessHexLine{00001d5a000023000000757073747265616d2f504553532f4e756d657269635361666554726163652e6c65616eed1cdb8e1bb7f55d5fc1a20f9112ad62ab79a91db7b5bd3162c0b50ddb401e8c8d4069280de1b92d6746d2da5ba0288aa07d2b8ae6392f01da7e41dffb29fe929e437238e4dca55d27c1368b783317f2f0dc6fe46c187b79c046a3245f067c457898c42223cfbf78f972f682eebe8a85f79466}
\pessHexLine{7ccb5a06dc8f36017b2ee28da061cb90873e15749531510c1bfdee35db2771cace889e91b255c6e36834faf4e417a35f921734da30b28aa30c27a68466844719db3041e265cac496e2e874347ab58b3f4a4f567198042c645146a8e7717c4768e491300f329e007c391ce085619e31b2e3994f04f372b9e68cbcf29960eb58b0511c0517382ca182a7b08084e2f12d4f713998739e73c1082542229888385edf}
\pessHexLine{051af09900a821cb80984491998e427a417cba6524a002710f69e633f8050805922011328f534049b00d4fe13e95c8c539d2bba501f76070b421308d8bd19a473c63273b1009b258514c0d0d041e843425480d59c74110ef70220960928005d338172b66b09b8d4e3e1d8d221ab234a1f05c4aeb691e32c1572fe99abd02d6835ac4098b401e3b2d3bbcd483ac4beb252acc9378074fa3cd6894b26c112792fb}
\pessHexLine{21dd7fc9a8c8968c82447f754bfed80302c991591ee529f35e0281f7c526256b1aa4ac75d82b500fc0a47d906074e5d365c09c91a080292c7086fc01b9872405821734015a3df26e47005bf286dc21effffced1fc83881ab8242783321e373eb098c9c8c08fc8cb7f0f4118f60ccfb6ffe0e73bf9f903bf28d6127d901b4995ee77c42b630f21fceeb049ffde59fceb3739cc4401dc81620de23cb0b80ca23ad}
\pessHexLine{bf300575061e5d122f8e182c7fef3704c923af358e7ac56981b304362dd738939341ff121227a08b29a89f0f5024f21292348ca1e0a630fb4ccecd689ec568d427e4b1b65fcb4e321fec3a625b63d52c85d53611890539cfe38ca34173304200a2ad26b818ad6221c05b9010fd562c353c920e8a48c3908ff3744640bb3db6262f400f9f21f6ef50a85aa48e3ca5b4e03e915c98491e2e9087af44ced4338735}
\pessHexLine{9a2f634069e5e353e94f7026380a8f91d90c6f40ab28c8086853f7014b53bc04b88f5007e199596422456e30c55546a34235857ebc401d2d94b35d357d7862202593815a896a3750b3320164d2a04b65c09b7218fefebb7ffd7681ca40fcd99c2cde7ff76ff97645531034ccfafcaed2d305c895bc7e9620425383fc59dd4a0d2b0a4b3dd44e35e5863f8e31a229969c7345727e35bb2b696ae65a97911573a5}
\pessHexLine{55dd2d4caae6c0c038a87808512aa351b61086c248b1079841e1eaa51c56e7833b1d48a193d92a066596646baadc413655556c12cafb71790e831a24624d6dc1c31ed28585c2f7bee79528bc8b8cb6ecc98561c80b0691266a630b402030ba9523f0be1f8da76cd382c63024603ed9b7a2006ffb51f87d1e5c911300a19313f0be1f8d53e92621a91cc88ff169a136cd48197880da692b6a66549fde76730995}
\pessHexLine{b68d477a760b87f4dbbee5bbd5b56ff97655d56ffb9647d6b34604d2ba60f60330920049daa8bbe67d17562aaa3e8f538e41fe6805ae942a33176c0bd3ba2775c62aa575cf31131eaae76fbaf55cc20244dfd8883a11e94d1991de321197f1c802a04350be5ac1f032f85067d0943cc879e0e9187446f214ab10ee8f1a75a69b485b41da4934708e23d04c6f27cf0c398c38a99ff558661169c7d5e12661621c}
\pessHexLine{ed368d32d03958d791c58a3a828c1972b32bcaa256d7cd2cd8c7c9a71364bbcc3aa70d97e3aa68403c8e92bc598809a6783a39e145c63c84352e6c827078b327e99cd8e94bccd00f84fa3158f7ea2305ad7dc5447865ef5775c205e0064d6cf6dac5847e94c52ac3c64e945d3fd206f4d106d402afd37a5ae6b49b0e96eacfa09829fa68d837c2927cc933d90cc34227851270954558d0e2e3345faff90a5b4e}
\pessHexLine{50dd93045dec49bc3ec976f1882ed338c0965b483711cf72a07919e79127abf382eb6b9ea58b78bd80c10bc83d000056b9cb82edefdecaabef41003e3e5c924fc89cbcffebf764a7fb2e3e8eb87c7b291f8ee76af8847c4d96139418a0cf3c6c4bcd1ec14a50ecbe358c97cd391f57bce34e249f3bf7e31d3921b7b1f9225784098b20434c414f367ef6fe4f7f2463309a2806758f72ac3ce12e0ed986228a6c}
\pessHexLine{0f1683d5f052b70361f9b1a27606b2f5df4e66b7efaae153320616e0bb94056b026f32412318992199e50de23cc182bac6c58866f7afc4c8b7330542be990fe1226811a87c8318fda5b649aa6bdbc75186d01fd234d3884e09a4e4b3153e8019d65dbc86cb4233c738513e513c13c834a5ac4f626ca616ad62a984de05f5f88a08d4349c1dafb163cb12a8b741f79927e3fa8c3c8d9532129e8e7467d793f3b1}
\pessHexLine{6b18501c58b665e131a322e06e07cbeee1a68e52e3122f103af3acc64de9b297c665d7e272bd61a3a453d6cc631f27ed672f0a9a52b225b41022964b74e6b1280e393019302f25a987083944b006518f7d2e5ff2b0fe52cfde69e5492c05421571ba9c25fd30aec870b615cb0324d1f25c6cb5d5b916b833338dd59636fb6dc566bf3533509daad62a8dd3632bc8e42b86aa4d7511c6de0295109969dbdcc472}
\pessHexLine{19580e8d6f95c856689041b4028d022aaa72307096a2d1b6c6281cf2b1c3816462b1c03539d7e6c74b3910053421fece34712b46883342ac47ad7b6982a90f40ca8720e27bf06f2de29088358c7fffcddfa4078410a1ed532e4124b30122e211ca225a327bae70f74549346f239a87378c680ea3846a7882cdca4631c4017f0fe993bfe7f8cb536d51cd19b4985b48c91ead93a74f32f7dd6df50e8cb3fe6eae}
\pessHexLine{de811a162f65ea30f678baf2f19dd273555b68db74baf64507d66deb3f537b0f536d1f996c4a460c7816f075862458c44ca54d4fa5814c51bdf117bc2a551fd3151a048b4d4c83b4054325329eb1053b07c6aeb38649af255cb59a0d5d0605dc0d4b69c84820a38389044e98a0ba4687bc069224c77bcb0932f3456b1ee0c02b6961970b37a562b3131fe6c02339242a306cf4e3cd6ebabe21554d135de27ff6}
\pessHexLine{de1dde3b6a7364463237cc9f452dfe2cea7465c08d765fd6efafba15b4c985495a9add58b30b8b1abd57d5b554eb453f16fc2db8141ab43716fa1a4255e22a30dde6506b895b99d5d54fdd3221b752af0f6507e240849d399d7b06e702ea0570df1ee6d88df876373d9c655d686ecfa31557775217b239d4d3e21118d96308aefb966ecdb05e8d83810b175cf230c4dd694e8b09a3a43a6503d511eea143b96e}
\pessHexLine{9d7c2131cc049281451104ca2538467101b2c8a96027228e33b989e9c44cc92509801d1e304b5eb41ea518123c0754404382a70683485d6e09af3716c618536f4fec283b474faf1e1f186f2dc661b035b2ad86dbe823c4c742bca1e16145970f5477476518f524428df17f386ad82ec0e8174711d30b1a4cd5b3c5c4a023a35a73c2515faf1ec2fdd312f96050e86e14fad764de1ec6edf6870adb62a7a89471}
\pessHexLine{9a1601dab980799893d83da44a82329f9ce9c313c14a47ea4503cd1fab506da38a985a01ddf05a877654ab717a5e32db40bf07ff54268414140983a4c2ce1eee6256bd11a46861190eb794b6605080a6fadd28ca2bf1162eda18d5204b40c16197ba5d167d3efc295947c6d6353807f84f76f10ce7a4fc74bac0b30b8007266200919ed13d7ca7b877dbc3f70f979955cb4c7e60ca66f9b8ebcdd760802faea1}
\pessHexLine{a6543d5a3f1839f14c8571d52574e38f09e377ac639092e4746666623b1c6d179367a3d428d4f6290ba0399745b2c2a8389009e641376c56456a41162ec62f212cdfa0f08b6ee29ebd77d5c862ed372aedc9ab456464644b380e58062e49404081277d19a61e9f32b056af758209ffe3fd0c755cc1970b4ff435303a0fb2d9dc58233c4678eef9c0b12c9c77130b00baf7e61c9a4fc8d6805bc96d896e7216c5}
\pessHexLine{e14b4eb6130b158eda75592ea94fab56306fcda32c878fd6e1afc0a8f999d52db8e5444384d2a711d27f96ded5091656ba61fa0753e9577117cd5e17e1544d0ec05b23f0b8e530f5acb44492e62e832f61bb811474a740c449b0d1a8fbf5858c6b729910aa6c454d5e88d28c2db5018b06270b41ec149204296319740b9c820ee51babed4516f28c8c67301675469980c64bad0f3e46669d4fbe28de4a2c03e6}
\pessHexLine{d2001a3274e87c3251f6aa16303bd92542657f13734ae7ec112c63c396cc6ae0dea4b2abd5e63ea60ab5a946d8dd749dda67ce95cea924f73e2ccfa34cc4cac2c7d63d2a02725e6f7ddd079d0d2ed0cb025af2f0f38e7b10f7f5866c2abb9c58db8186e5b8916b956f411cd7cb37a5e607468f9f50c4b03d7f7284cf57260bf575cde5379efaeddea137000bb9372b5f2d19b2f6f313eb4c756fd031c85bde49}
\pessHexLine{87088052e994d61c4b99370cf12a1d3ee530afd22e06136af6f270ba9e546f8476b05d5b5fbbd5355b1cb2a54caa640fe5ffd42624ed1d1b005abd2aae0339b3d7222b82c7ae1accda02476fe7abcf709582da31a0ad29b79045d8104750a8788fdf970b1dab6fe8d01f6082910274d591f30563d56fc692dc7c0a97ea830d549fd351a71af4672fd8bf7da0ea9665d3a97bf9c18baa735b944c7e00d1784840}
\pessHexLine{bf6938213072ce3f2c24ba2a6d4a9bf118fbc5b54276893b604a33eb5955b5354e278d988f51d5a5cacbef6a86036b35a66110dd36f89590ab811a849a6b9ca73f6c73ae70fe576dd151c8f69c16d225eae08fd2eaa4b3b98d0c57c8f0f04743665e22739ab66ebd7ead7dfcb872144ef702b1c718603f1f5b44afad6368a76725df537d40e86860a204c6537da0e86860fcace3ac9e6d01f7c867d5aead0dde}
\pessHexLine{54815249cd3c724f764ee7f2bac893a665d74db73d55922e94aedb3be0ae140a22dbacb3ac2dfbe4d74264d91b446e9cdd2d99d6b409ee8fec52f5b27dc99352e027465c97fd989465bb6967074cf760f1ecba80c41956c28ffd2ce9961d675c15c2a475cf43fbbe11e35221b6fd54fd80a40c44bdfc40526d38e36792c5956ad5fef73f78ea1bf7e7ac4dfcf181d2532e77516968f8bea113fbc9751f7586df}
\pessHexLine{dbb72ad3319875a2b3bd023aa3fa56fc61c72dbb33f5cee3968dc98b957597fe4565de9f1d907997e434a6df9dc560ed04c1111dc3d6930d7bbb6528c35e3dd35b62ea5f6b5f5985945932716cb0afc21c9cc9f59eaab08a4b5d5a2aa55cce6ee32f08fb6ec1dc95f597a0afa9e22c92bf1ba1c8053187ab71e554c9114adc72d2e527a8c2d57cbfe78c4dbbfacea5eeea8bf970252ec05f930ad320f1e96919}
\pessHexLine{0f6e842a5789ba8a67c6b9bd3b4396ed3434e4aa06518d806e1b8636f4605c47d3d6f7bbf2f681b374e673e1753580ca4feec74e635fe26575e727ee7e82ddf069f8ee5ff57aaea3b95fd5820fd3e4976c9a9406b564d98db3a70a4d8de664fd5d8c9ee93d8c2f33eebad6bb56a2b2712b0f5767501c7dbd2b11eb7bedba43e5b96f8c232c3e773d4866e5ccc1e26a0e25cd6253221b2010d49d9b230f43cd31}
\pessHexLine{267498341afdd0158521257c730ce3289b38cc1c2cd5bd0643b83136708cfa1fa4f9bd7cbfbed8d1175a70bbe88b3dfe6d439eb51c03c0dd7f3cd19dcb3f21b88cf18f1eea2f328398e25f26a3aafa28f68ce4ed5772aead01f27fc8cfba7c3eb16b19b57b35139acb0ff0bc67527e81646533e542ead8abb3d82dfc1ca7c424299aeb248fd671e059ef8a838fae2739eaabdb0fa4d5789817de69063d0c7892}
\pessHexLine{802c66f8f8a53c8c41e84c1ef8939afe19f994fcda36880a1b0e7444fd9fdf2e75d5e10a50aeba283f7d4e74358c8525626ea6ef6eb71b6d9bcc642f6f573d2abc9b3be7287b34e99815749164c59aba05dfae6d52377c06980c50f9496768b00f40f585105371d57b06c5485a3615ea904ca720297b05569b4b360b76f321258ff960f46a9d0174a33f5ba88a3d3f1b68dd40cb84e487b5cf327fe8344f37cd}
\pessHexLine{e8b04e3db0cd3825992db6e974f0faadd3d2a4638d13ff0066f39ffffd1f504b030414000000080000002100bb222c59961400003a5700002a000000757073747265616d2f504553532f4e756d6572696353616d706c65725265736f75726365732e6c65616eed5c5b8f1b47767ee7afa8200f26a5194a33b2b5b2b432e2999177e548b23c54b2c10a636eb3bbc86ea96fec6ecec5bb0bec43b050de9200790c}
\pessHexLine{9c8700ebfc82bce7a7cc2fc9774e5dbabad9e4702eb204ac6dd84376579d3a75eee7d4292659b08865af972f2671e48b28c9b3a2122f9f8c46c3bd28f58ab34359668bc2977bd9220dcaae7187dec97e26a7d3c88f645aed6765d535ea59e605b2f84d14542183ea1af3c2aba263a9469a753b97fc76e1a5d52251e39f4baf5c1432c1e2bddedfbd96a77956ca23a1a795d2afa22cedf5ee6cff4def6f85052b}
\pessHexLine{b2a990c7b238139e5f2dbc58a48b4416918f4fa597e4b12cc46c21cbb2d77b154a9117d28f4ac0d9126afe3606c6c2c74eaa724b14de093e5b1adcf1d2594c93b259e125789f875e297b498da8987995c40b2f0d041006a251250a398bca4a16a598c8383b115e210528812d06625a64898823bcf5e29e013c144f78071322a808b33828c5342bc44991a533853e36ea95e2440259fcadb0153f2bb0994a94d8}
\pessHexLine{811cf2ee087daf88aa3091154896e558858856320a6956616e19cd52e0b14881685e444944a4dfa66d0062593dea11ec52e65e418fa6d1a90cb64fb222c0db248f889ce522c7462561e1d166a751cab418f6b6eff47aa997c832f77ca945417163a458510b430fc8a5c01d7f02b117cdbe615cb3a2542f78eea8f226116875f615264558b9f9f465914d8150ebe93705913a9d75c13994c1c2570469be388880}
\pessHexLine{72e587adc77b8597fae1de2298c9ca81f7dc8bd2a63aa9e7fb5921cdf327a7d25fb0c0d6f3b4b4bf2c1475f1b2f1fc1fd2084c4f46597c6cf6aadf3c3905c9ca1a2474605b8b0cf8fc5656224a5926b40a04675e00fec790421195027ac45c662905cb12f059542711781455654ff333c0b87c112bbcaab0902509e25080a9008dad254a12c713b5e5fe818c2b4fec8987e2fc9fff6320fae1013ede15bf14fc}
\pessHexLine{821ed0bb3d71feee9d9a39f2434956ca0c78d813f88766d0a0bfd0ffffe5bfc5aeb8a50688878fc5e40c63b249058a8bf31f7e8cb64488ff8a697cfec3ffd0fb67d8e23091c938f1f261928b700fe3430f7b0da34f1a03c0ca99e421911d92d308189f619e9d8c6339a63f45340b2bd14fe9d52e36313983eefa5120f119143911116349b3e26cb6ab51bd2d7680abc81239f306167e60e0d3c87129e3295611}
\pessHexLine{e1c130959f60900f41ac0a486456e0dbfffdaf6114244f7d2f4ec46bc2a95cf8fe11712ecc9964bc4ccfb2c5324bedc132b1ff5c8c6aeed0c71dc67d6448afa4993c8757ec65a7863f430b5010049af2dc32c383b09c89be2fa3f8203aa615a3296d6b9c2c62a61623a72561341880e4b4bb34262f04d3a484f74b71ecc50ba92c1ed95deca52083924248455678beb2bb4954426c31aa724d37085715595cb2}
\pessHexLine{add2c654fc8e88dcdfb97fab5fcee15ff66eef0c06b777eeff4ef86106516f08b28535cea6c4755928a916fd3df1ac2699965f16caefc4b306d98ceb6ad8b7a105ace73d8364ecee58e229b1288c5810a2443a920cb1e78a25538f1755739ba2a186113fef4359fa0614d6841c0e2cc27d5afdb3815d5d5881f282e0881fa4303863784c47ac0cf898e6b1e002c36caaf5035c1ae3df10c316e9944464136af4}
\pessHexLine{9664364a0379ba07f3431ad19fbb549febedcfe90b3ecfd77360c4f6763f2afc45540d2d5c3ded99dd7d07ba2ba66270098b5841b2e17221b370c9a9542a6968848f8a4cdf3386dbac5aff05bc15bbccb00631fbd614c450e5ef5935b45151100ccb5d4b6229770cf5f126a0d6ef1345ab3f2a551a2d128a811cf33f939852810f22c82878420c11c8bc0a4b72065a7762d87b2c83593dc7620039153f883c5e}
\pessHexLine{a83003c23101d3b14210cd1033f8198201e832c29e864a15ec155e659517334b61fbc457b0da8938fff3bf1bd6d2c3f3777f8209270607226a307439001d3a5031bc6178fb93ecf4658d7a3080b0272d4d83c06245d685f377ff26b06e9f1665004a4f5a405aba72fee77fa54d94122ea2c8027610723e563639512a244f41f6c628d214fc15fde92285bb188bc75f2c7b012206308127a8fdc50b20db46c84a}
\pessHexLine{55bfe6d3d87a74448bc140bb93254993632654f842491a51a3a7f6b501b9b14f86be65b6860d93dd1807f0a84534a1cd9788e53db12849c268457a8d55e98f72a3c026414e82d0978249232a812cfd22ca79276f6591ca18401141b2dd0483bcf5a2a39c18518fe9df7f8b37bca1bf6758fbc6ab02daf0c08373064482b06edc3f7a7114d040f1d68864dfc6740834296e7c92fa19247f3654381fd4bbe089c0}
\pessHexLine{f0ad08df0e86f55e1e3b0259f81e05f16f9541412c53865e2eb7c41cde4ffa19823984341414f0307e297ef9e80b8a756aab79056aedb6a8157a0d1df44807fb618ef04c09df28f7d47e6eb3415a523297384fd34ace64f1653ccbd86aaca60c56e53596a903706be5616cfe75a35e0e27a1791410c39065a9ce883447f148c141fe024f00e294d1a9805846b40612af093d9ec8b30c2e9f6602fd196c5aac6c}
\pessHexLine{dcb6d49c7623628e0f1a164fa3aa8262e51a7f7276282023370a77e33cbdc6aa38bc7f7100d857bb6c98a4264729c8d35251c74a7d2624fbe100a8df1fb40cf373ede32f82eed86313f43c16eb648f37b328c9c3b6403940e69b42819ded04e387944d402a37d80185ed1de1d581c5611dfd19834d7840245d8ebeed6a13f60a8dfc8dc3b803644c83e1ae1de7d3b895f9c446788c2c30367eed39e0ccd8a8db}
\pessHexLine{986b171d1456f3390773bc9eced01cd1ea2d85b44e40db8a38b5bad611fa5fb9b25e228b89d27c61949936b7fb8b769cc59c5a9554ed7598837e87f56c6b0e510a148284d6493d2d648171f6e9e256739d7c0517fcbcc243300ce8cd12c9b490f305ecfcd976956dab325fa46c812df7215aee2178969e9d6bdd04d5c26240559411b14c6755b8454535aae0203f267f2ea8b2a88b775d8ea3aed48d6b2c7f16}
\pessHexLine{cacec0d421d06672ab10bf4ea05278018206a2c2034ab29774e0d3daa74114c4c1453e65cd623fbd1e71a04f8bb5d2b603bd6d9dba20713918da64231a3889555e1b776767aebb58b5c9e7d7740b2f36710b36ff033dda49d581c3db8e6065a96242bbdd121bd74db2d9daca097fac4b8491e3259db07779f33ae6386845d0145ee0493de062151a3728306ed546d64d6dad72b1f7b8bd325fd728206b671a72}
\pessHexLine{d5d7d91a841b4f36290b98bdc0bcddbddbde91d5dada33b4b3d1988fa908ec9e2a019e8a33f1756d0d4ff15151ea6bfa7a86af67d62c7c6d0cd77dac7d0be36ee1e577da46df7bf0293ffd1a4fee5999826cfb3c65cc83eeeb2130311a204de7bc88fe21f2258bd816589bdff1675a31881094ecb74ad9fc1208ef0ef47a8ff19faa4ff109093bc9bd0ce9283227bf207f462748d6ff65c890d8ef95e0be757e}
\pessHexLine{dbcae7f98b49e4ebac880f9fac47b5e75f546e82ef51e3b9bab6a50ea1a8c84b1e372bdcd3365df6ed72958a476300cd4bf1fb54cc7505ecafd65daa754e2455594a4d809bc8c98984bf057e62ae9760b6e9055223ec37e0ef1490dc02b9d094386507180475b6fc5249ead08b7380ce4172630c0c6518fdc110e9bc1c2ae9019fb46a19f5ec74eda4b1e7effeb26ed589acdec3a2c64c04545c13591adf6880}
\pessHexLine{6161741855ad6479169fa55912911f66e4378db85651a219ddac0b7e57062e5d29e5559de5a55ce5c67b6f78547b54679316ac7d5b1b8965c66b9bdc76598f5a8145a0fcd3c3969f5c0f55952b8ccb114b731f6bcc30184e60567c59cc54f0774ac1dfa93a500a133d7bacf787d1ce31eac404936d57aa2a770671a688aa969ffff06338dc19568597967afe960887bb8d27540fd5791c9f5b508b8649dff2fa}
\pessHexLine{0cfd4e9422d92a2917b3f5dcd2646cb644482d0cec590239d5ad1ffbc8cf20dd6f8c25e73fcaf3f689c511448257d887228b37a4d040413c75cac60a0d092a6d3a4323ab7a00645d9d7050a2cabb8b958bed1b308c42a5378669aab68c20d519b5e59267ecab477ae1f1d2aba3e552898b8cefe5d4a2d1df136f6a97471fdfc03ba65eb528bcf869a51b4df6bd9c9441798926dee668bf738a894a9afb00218e}
\pessHexLine{1e2d1f1c5a628e99bcd7c0b09b692a9b67843f5d8fb026fd1294b10271d42c477c934a6862ce9d3d8d8ea59dbbbb9f6e832d126643772fa9b8a1436055338a69bee890dc7e57abc530c1baacd67ba4d6b420f9a095fc180c0674dee31e3a1e62955767b9bcf547f11ac140858fe2f048bc7e91a532c9ab337ce91220852f176a2adb8dd4c2be252d7a8b6a8c119b2e3b6c82270bd910e790d8733868b59168fb}
\pessHexLine{bab4d0254003ca4ca6d46e107d2fbb9a5aa09e13f23f707c4a46f1954f7cf0ec0f228d62223f7976fe4e0716e0088644a179c12e5fbc567d2b5e3ea6315baa8d854ee0e86bad1470d3d54a7600095b06ab3855d2f2d6e87c03bba334c4a62b75de8be89ffad49ad17e6fbef00af287cad4ebe36623aba5a15647e4be2cb91f2a62ef6e84c1573a8b186d50c937e8185ad0acef60223a8e91cdd009379061e431}
\pessHexLine{028589ae69dcd23d35bfc6a755c76bcb64bba1cc81c9f09f0327227d70eff37b0f3ebbfba0b3caf50b4336bc3b945eacfa4c968fdeef30e81b2f875da3ca347aa1d9da5dfba91d0ead028d528109a4416fc0b71bd8cf921cef88e8d41532f4c32c2beb529953201b71b43a7aa1413c14561bfb9d900ef990dc00f255070afec6d9c908066660ca0008973ae77f2f8bac09c34166099c3a5f76ce792eb2d2872b}
\pessHexLine{497011e24eda747d91ade34ca50a0fc5fbd38e5a2dc8e9a829a3040b3dade9b29ca59049b1c1b676339d73794023b3531144104df9a40fb273d43c60bcbaffbb3ae33663dd8a729eae8158053e58597e7dbcd1e92fc1500102379b28efc8808f74e749e8378f393b29afce897421bd9383d6ae6bab5d032553ff535a64e277ff32b2a7002893c6766c9c6401e2e2b2324ae376601a1a4eb6686f88daea242b52}
\pessHexLine{318069a9ac7bbfb8f17d5b965594e806616491086c0a5907a9f4885d477fde0e4c376ad8e370744ee5cf81d3dbaa815ea94dd06234b77af4ac9138a966d6462f2265acfd46c3e5c02dda5a1c2dc4be5e52956d890533cea46dcd958f18ecdaeee182cedca801b0c6ed31ff7dd66829b6a70fad6388d64184d075dd25e21d737b53cd97d72fe46fe13bc4fca84138875ecdf35dee1e7079a8ef6a04fb591c730d}
\pessHexLine{6448730f4c69c1f418cc07c31db7e56cc3d9ead0ab3ac98e4cf784eddb502ce7065ade02f93b31af4b3af5662e2b721d1a0205991fd567c93a7cd6ad4589ea1169352f93a4c4b2d82e652cb911c90e8306f5267c15479f17ab60daf661b69a90dcaea8aec03ab12d2a1fa4f1c83daf5ddf44b364b32e3e76bb64974e67afcf655b74e63fedf9e465db566ae3fa81385d2370059e0facb56c27183b3b1da6c635}
\pessHexLine{fa6c8fafd8ab651a44bb34a663e8155a4cbe542641220f27654ff9229bf696ee3531798cff970f59cf7fed055ee215aa26b9c577181215456c9b16457ea5af9571a6ade0ea1adef6b75fbd820d815f2fd832a4594a0d298b8a2b35e48a19815f7995dce702240c7fda61fa950fad2d66daac24b906d4e03cf4950dc5585327bbdd71956f1446d36a58d2ff9f1c73559dd0202cb0a43af0d5e3c1cda1b933f532}
\pessHexLine{cb625d32ed8322925b99877335d09d604580b6385443879c68d90076c837da56ced9b75dec438a2163f9ed62125576b6334f7fd457d05e517d9a7a7cf41d4753cfd5ae456341d491c7fa34e163dbaf9f66ef67a3b5cd6a8a9fb95ab3b91032762d19d6c2a38fcc3fa7c02b55f1947b6aa654b85c3a566c4be598b1d605e4fac44baf62014dbb0141ff865c511b13d53514b5cbb42e343637d01106b595ca291b}
\pessHexLine{2f852214404cb7b81d80b27eb28ca9139a1803e4da1ca3aa8b52aab05e4581da96e8d2145918e009bbe61ce89bd313dbe6664313b7dfad2b2a691b9e0fe4aca8fab269f8b0ea70fa29d56fb49812a8f31f7ebcb21fa21b1aaafcd221d7fd3aec1ed45f74cc3e1f3444bed385ee5e70727c0d4abc373a28fd3a718e732d1556c6721de95c473841c1dc495d42a47d3d74a79a13d36e52b6ee6fa9aa60bfd3a05d}
\pessHexLine{c8b9813ace5482bda271e7f3155d3b8cf7bdc1c069d2c9c3b392efb57370608af0267460b366749e8efbfc78c17718f8aa435614887a825e28e39ccaf811dd769f46fae27054d697d775c76b9dfad7497e97aeff86de7ed8f4a3c3c6532b6f31f57cc9bf53609cddf542d8813d115c3a6bdf6d1c07ae426a4e21867216478d70f7620570234eee9c5222509f24da736e75338661afeadc5a7993859bb23e4c92}
\pessHexLine{f1f1b6c633bdedd5af1392a7cdbb42ba3a33eeed76643c4b9713d6b5c274dc64edc0b2169b76018313a0ed6cba5d9d64ba96dee8d9b37509090133c947cff96109fe3d085e44fdb2841f66a54c571fffb52a3b1f85b978895c4b06f63715862d4caf9ee6da22eeba5b501fb75b3e5caaf75d402da7deb78bbcb059c2d924fdee2ae02dd7879a759a8aaff6de5a3de3fea0bb07aa3e55595986eaf2d6bb6af156}
\pessHexLine{2bad7ec2bfe6703c2ea0118fbfa8cbba2d84306d79b9e5422fffde8305ac6210831162f284af439a17e1a1e99aaa6a4dd741bef9cd964fca3a9677f598ad997345a614f6c24baf51926cde736906176c8bb74ca193338a9cc545db969eb52d71364324c1270dea476e5a1766ba7c59975521fbf3f39d9986556bff2c93dbc3785543d33c0ddca401b46bc27b31b43775bd47270356d77676bbba20eedd6dd7a6}
\pessHexLine{27087dafdfcd0a7dd85b7757e48a977b006ebe09d80d0ba20073b809b86e5f7f8d3aab1be7ac96ef4b5c5fd9e83e093919626f2b7e5291bc6b3df9a7bfd46f2af9baecab1334be5e4ebf4b16f1c9900abb7a1d570e4d89868228a70ad5be6ea8acafb995aeae5b580b4f45042ef1fcd39dfd17dfbcbaf32a9b821a912e393f1269864140834a42aa428cacc12b8063e11567bde922558d6a649423a86a6a7342}
\pessHexLine{dd27a6ba7a57a70d0a9371617f91ede74b19377e29431b28be9a71c5ecb5cff71540822c8b6fb24ef6616e82bcc7025d7fe9370c6be76514965a802fe5e5e6c66331175af7249c22fad0a7932192db9dbb084e77a82b6f87c2d49dcf5679267e67eeaaacc1dd98279e7eb31bb802c2efa95a795d697ccf9995b4d875fe46a69203f740e252d79d2fcdd24e66362fdbac41d615a88f0567f78e512b4db8381e53}
\pessHexLine{e7fa2bd2bfbe96ef55f72c7348751dddd06f69920bb23ad1df2c4c9f5f3ee8be34019d1bb3c67ad810f86a4adc915e3b3b5f1954d75014e997b36bcea48905a0f3d123d5dee45e229226f7257a6f4164ddef7c8148a6c1fa5f22fd7f504b030414000000080000002100580dce333d0600005a12000020000000757073747265616d2f504553532f4e756d657269635365726965732e6c65616ea558cd6edb46}
\pessHexLine{10bef329a6e8a16422d189eb18a811074d8204bd342d6adf0c9558514b710d72c9724959fe2910a86d90dc9a437b08e05b9f4c4fd299dde58f2846715a01b296dcdd996f6667be99759acdaa843b4e5e4d13118248f3ac28e17b56c68998fa4f254b2e9550fe49ce43c19297950c4b9149e53fcfd23ce14bff6911964c7ef6f6d342cc3399a5bc2c44e83fcb2a39531f1172ca704fe838df9ef1659e293e01bb}
\pessHexLine{4e712dcc71f6c65f385fc28b250fab924d130e05a3099600cbf3225b8a543f2b2833c805303983d0c0071229b92c119c729cd398032b4419232e54809305574a6f8d7941731c222145c94155a9822c6a55c92a9df242f9804244e1f0a2c80aa5772084059f019b33215509252921c7908a1065a3ff4a0595c235d34b3dad18a12b7c67bce73859ce25a8107f66f04ccc7fc839ea44d98e2359ca55ce420e3fbe}
\pessHexLine{3839f15f5529476f9ee01f8eb3331e0143d94fb50fc0957004ebdffff2c05dead107cffcc0d1b103b07efb1ecef1ef5b78892879e9174cce39c811b8e3871efc8c93f76089bfee3e0ecee13ee0dbbdce9395ee38684056f054eb0e4a5ea4c1948e17ae8ddadb5fc18df5f0f5df4bfcc2fadd3fb87b0ff611d9798df10821012d41ed66db6760b052b50800570bef0a393a4647e3acc248834c2697702633c439}
\pessHexLine{138b11e8515a25769467177624f9dc8e306246b88f9b491ad07aadee27ce12df2c67e573a6ca09be0e5912d6f66893fb16acdfbcefbe208f0c2fad91d307631b9123e620e181e249042e860f668828c54294979e5dc7979840419acd8210f180abe2ec025d454a5ac7e14e4cc639339b023ddb77dc16109863f8ce8b1d5bce4d70d1077d4540e9278b68847ed3888db7aad41b78b2983662cac473a013ac13d5}
\pessHexLine{36bc3e74c2cb06faadd70b33135c37faac98e62f6896c218dc4ed648a8276e1a8ff58d94cdb1c46cc12156f4ac85c74c9d546950eb4083122135c10c007c8c7e6d648438318c036a87eeccd8cd9c69adeb459e1505db39644f58a7c8590b64d2202c71e177da3e70a34a824d5d387e52e75d17854bb2a53784a59e1a42d499b3b8eaa8763feff4baa96312c7b58783791ab0d92c1011265044cb3e6dcd4e9f6e}
\pessHexLine{fbd24313fc7d2d88fcc92ce7c4e108cbc8546b0f990c7932c12a20e41c43a871f39c10d558e7dc564c9d4225a59096da4d1c0a9c0735b42eb7f6d66c0431c59ee7238b616246656df256a0b7f13925587169a88e9239322c8f350a21db80387e52bbbcb880b3f59b3f3509a0b92378c54a5fdb9da5291ed3f9c469a86aab70603adb3820fd8d0dc6892de1f25f023655c6a5314ba21108b9309c4e14ad07f406}
\pessHexLine{bf13d48136a0b43a1fa9891863cb11c6427ea540cca82728b11a5705f50d171934be6709ea45e25bf0628eabda0e40b70442ea26c3072cdd548173b1557febaa0b0f0f315036c2557bfc1185f1c1e0d4fed7df74d8b096bdc5855d82c3860793a2812137e8ece0c11df86cbdfa83de6c71afc9bb63b09837d8bbb379b55efdb65ebdfba408b2ed2342d28651a3ac2aa8da5a4ea5c30c1e053a8bda1728a9d9ca}
\pessHexLine{d1ae5d7e68e8541fc626ab3487e10e1e52cd2c632be1605080366b50849ed9a6a7bc52b129d56735da49c31d36ea6d40eb38bea7279b4036c916f38dc6c354e79bff6ce30ddc6f88f9e6ffd879a3c360aae8c81055d04167c00d16582a00073b66bb6d51c74ba407636562677acc41b3485bd8307d9c3f91170fbd5163faddb61c78b5c6f628896f288fda7cb04b365aa863fc9aba5b6019184874bc8f84822e}
\pessHexLine{2418c97748765c741f0ebd8d94efbb2fef653b3df689c588b1a16539dc7068b38de03cd8a5a0d3997659dc0ad9e4e1537699a0de3c4b2ef18e8877b311f0054b2a569a3b92a9130df1d697b9ced52dc1a585266199499ab73743a264bcd66ddf89aef468657cb5fad49de84a37017b70ee4788242b10627b5a8d7cebbe6b2b9b3ad32bd3f85df53ad26b0b849648edc9c73aaeeb5b437ddb46d1a87bdc314142}
\pessHexLine{23eb2ebd293d7684d90abbdd99b6003d8865b33d329d43a7bb90ad07ec39f7ee1b54e99b253a75e446d0f4c40d0be94260ba37964d7f75ab7bae2e8e7b2dbb1bbf6cf57ef6d6843ddf7af5ba776fea65734fb0577772b2c3b8dd0bde5d8eaa2194dad37450787877b46a9bf0ea96b251663a2cf21d326d888d26598c1d12954edd00d94673c7dd8d10ed0f5df4fa2cc5318206fe01f12f504b03041400000008}
\pessHexLine{00000021007d6ef4a181030000150a000024000000757073747265616d2f504553532f4e756d65726963537175617265526f6f742e6c65616e9d56cd6edb4610bef32926370a91684947074e6b14edad45601f0d8758912b71517297da5d46b4d1635134d700418000412e059a3e41efed9be8493a3b4b8a94293a492f22e7ef9bffa10a9556390f82b25ae5220151944a5b78f1fdf57574c5ac5092e5dfa9a2}
\pessHexLine{cc79fd40e54766b35caca24bd4b833c244d7254f04cb7fa864e2ec90b1d53608bebde175a90cbf85c6de709207c1d9ec095c826ebc80d9564cf39956cac24ab3e4676e81ad2dd7c0a0d4dc245aac780ab22a56c8536b588906ca44303b0b02c90a6e4a96701ffe4f55c1b548ae09f60a518320e5eb037458c339ec7f7d3fa1c75bd8fff6c691f0ef3bf708007e81395c3c87703e85c584e8129ec202794800e4}
\pessHexLine{88710fe71707c01aca83a010a91385f7d1026deea3e504ce604962b126e94b58c2fef51f6865332e2144ded42bf2dc70b29c3ac54910a082d2bc681dc542be625a30d9cf21ccea39becf3d26d10ba46ba21748973e4dcc96a2f08a612ff60986bafffdcf216fa0b7747a8432e03b672751ba745bdbfa2432e90dec97301b20627517aea86d055e627b5c37ee105dc8b4a2c940de4ed88cba77cfb5720d3538c0}
\pessHexLine{0c6e1ab85ba88c901bb8946924a445155749ac1ed9982a491043646dd775c20c378ee17061fff15396ab29644aa75ce33313f8932bb3a5777aec446ab3fdc7bfbcfdaef34c0c53e6025bba361e30c39613ff9fbf41f3b590dcf958dd412e2436dd66533822bc431a9ec6df3771ebcb7b2bd52e7669dc36bcd676e8853279c4954f2bcc6dacd6b15436de70723d8972fe157e690babb2c425eea6f2781bdfd3f2}
\pessHexLine{1c8f40b707641b73add56984cfed82df802bcef2c8e0896a2d3f4cfc44fad04ae8b8cdc4c209d96c1ca79bce0fc7d3a9569609f955b3d3bb33bdf5afdb59a5cb93b157dcd95fa1cf707e14ca83d5a14080d72cb171a1d21867da3acb030845443803d331d4e5082a41f5a233dbc770db33d195722c56b33d80ba5a11e871fd07f1752e4e833a9c032855fe44a8cbaef363495c3cd2fb163e719c44c98dbed41b}
\pessHexLine{08d79504dd8cbefbe6e8c676d20442966565321f2ac36813e2510e9ef0c0f57cd8ff7a24e17a7e30334ea519e598a6d92175e2794fae2d6ebf947cd355bcd7e01dd79f199c531be30394bde3e4f1fcc29d8f6fd948778678be526ee908938e5beabe0570438cdb678713e50ed9836ba399c46bf7ffaf8d1777e7c37de37a147d37bfe43ec45f780cba6c7315598cdef47128412ed3b13f4aff01504b03041400}
\pessHexLine{000008000000210000fed6f22d040000790c000021000000757073747265616d2f504553532f4e756d6572696353746f726167652e6c65616ea556cd8edb3610beeb29a637a9b1bd1b1fb7715060db22b91441b6b78523501265112b890c49edcaed160882a2e84f4e05d2020b2c7209d0f6097a6fdfc44fd221f56fcbce6eeb8b4572e69b1f7e33c38c47454a1d471441ca426099e052c3b3cfcfce665f1619}
\pessHexLine{952c3c7b5910499f73ae0f089d721ac72c6434d78ef3e9392d05577409b582a2a1663c779ca3e947f005cb99a6c0724d575482a44252857ac48828e031e88482e4451ed108f20a9fa428b8624a53a966303d729c9c64540912d2a1b39a4bb2c278b8a0393cb798243de5994869e938118d81e6218f309e0adf1570029befde7ae096f8853001959edd7b0ffffc66ff4e160e80bb79f353397b081f833bb7c737}
\pessHexLine{1ebc00b179f3f304ecd17ce4c8ab4c46d498fc6c4d224cc696c5ce8ed7daaf2dbac65e8d7734c49ea0f26cbee710ad620ab9a4596dd9af62de1b2c1a83a19302dc619e04941e2cda6bc1253a09324e7bb6acaa5f5fac1f18d143d17ef3c46edc7e6bcdbb8959bdfaf592a4057abae54de9e1116c7e7c0f4f1a7fafdbf4dc7ad7d5517703b73611b0f9e1772b37ff801c8612ac113521971412937f706bd2cc48}
\pessHexLine{a07c49fd94fa399719b8fb1cf4bc999604199cb4406c078865f70452586cc0f3740de77dc10958ed09b4e051845e76ebac4807eba76665f3d6edb0ac3b97449f12a5073acd9e9133785f53c92b0c5504d50a8cddeaabef491fd96836083c477823eea3d4128836c94e18628a42257e88d6fa9bf20ace4dd622768996f083c73e3616708335e03fd3ec92e9355ea47bdcdce62398db121880d392841a36effe70}
\pessHexLine{11c95c008be3cdeb575b389877cc7522b1b6ee20c636effeecb85fd7c561f237f57690f8bd0a1be3fc4859dea50aacf63efd0f5707aa8f56f7789b30f932bc2503e2d64d68098562f90a12cf8c83297c85cd5ed911339538632060f5b48090e4a0b09fd30a866905621a300d29bfc21e49f348707407274984343343c1f45af552eaa766a769383755377f0b9bef7f31ff18cb351cc3e2311cdb4f010fe0212e}
\pessHexLine{6d8a52aae1c2546d075382688f32165598b6b04dc7bfb0daf52d0ffbb06b913dabcc62abfb02d969725c9a19974307405345ab65c7a9d685864d6d3c1daf4e868e36f46f1b1ae6a6a8b229e08ae9c4466c0ad0c46f7bcb790bb0b487aa084d1b624993125384adcc040be1ca3732cbaa118894618388153cfae431f08caec858001503d478081668e7b1310b24092f30e726ac45cd5fd71d86bb6738d6d2bbf2}
\pessHexLine{bdbbda333aef93b9bd3e4fe02e493da0ce922abdd518a95877b7d8e1c1ff09fe08e9b3e8011846de0fa4267d9b46f36b7b7bbd36c10f69847bd813dacc9888b772d8a79ab90e3b1c01fefe0b8810d81d9e491ecd68d998c07df3366917db2e8c3b0110339a46beb9de4eb0f1ec80adff0c3faedb7f55992cf88510d8739bde4b4b1a16969a3bafab9bfdf56431ecc36d717f6ab4f7394e5c8b3dd92df8a5e360}
\pessHexLine{9b1e7da1ff0b504b03041400000008000000210008f016bd52050000c30d000024000000757073747265616d2f504553532f5061727469616c446967697453706c69742e6c65616e9d56cb8edc4414ddfb2b2e4248eea4c7cdcc3261105132484880469ad98d469e6a57755711b7cbb1cbfd48941508293b368865362ce00bd8c39fcc97706e95ddddeec7241029d3aeba8fbae7be675636b98aa2b219e72623}
\pessHexLine{332b6de5e83be1746ec6c90be144f2b529dcaa54c97351c98fe1bbacec31be6b91399345d157376a59da5add52cb572b106c1145a3934fa24fe9b99d9560a5bacc8d73a69892d3956da69a6ca12817d554913453e3a2e85a2baacc543b7ad5586754e148da993005999aee6013c572a41f9f0eee86b4d026d30433c185d7449eafa854d5ccb83a62c56a56ba154d0c281b6d0bad0abad37778706ea482527997}
\pessHexLine{d0331adba690a25a51a655f6922a35b3735547a6988bdc482a85a9ea218942c27645709e53b51105a08a2ad327ad9190a9b41292ad158e66b676e41636012edc64da9a4c91985b2341a74c999cbd51972a33303213b5a28571da360ecca2983255142b62ff16303f894e4651548899aae1514597175757c9258c81f80bf6e015bb388ac4785ca939f9d38b605a2c49d313baffe9d7013d398f88de3438b24735}
\pessHexLine{fdf31b05d7d208a7c7743aa0d1889ae434017a9c353dc2e9cc9fbe20f9368aa49a902a322b554f71acf9f37330691c96ed03122ff66cf1126cc3fdfb3f62fc5f7acd9f911ed2f7c225332bd3dc514a5adfbfff73083efeb7e61b31df78455acc15d478114433cd55ca3f217de28c496c05aeed84f52d13537feb064fc9ced45440f380d578ed35325b201b9141379d05424ad6774b4dcd6108d2900ae0a5da07}
\pessHexLine{dfecc31c742e58e36d18c38e67f9c67b778843595964b15bf9a7906c16b9d83e97fe27977b64ad9d2c10b7d2fc0da1e580ce69c95ef24e106509f4904dd4d2e1ac965cb23bce404cd28d51415f7ac8153da30efbc59bd73729deb2b661f39a1df3ae9ab16f4ac1c470c70daabdf8fbaf3d1821b674131e1ab6fe0879c6a0006e9374ea559b2a5d9038e4b7ff537193a7212b279cca9ccc5d2677097be4399f5f}
\pessHexLine{be575ebc6ae0f3a38eed52ebfedd8f7be5853e5729bce7ecd74dc15eec791a0474b696b2713aaed9dc14b40d21dd95f405d6f1f473a0e559678847916618351f40e1a31af8f632e5dc574f48836a4137f73fffd21349335b4c2b8ab75c16ec407df7f8300a6e79269d108f9912515272ab95b73d5c8beddecd0d9b3bbeab1a88d8b2c9050f9b84d0883b9441538ac2954de6523f4ae8cd1aef5bc60b0838dfbf}
\pessHexLine{fb7d539a5cfbdb2d978967b8dba0f51d4ecbed26c769858e56ab7cd246acc00c1115a64680f64cca30611559fca928b3b6c295708ac6b9cd5ed65456aa5615c69be7aa314d688262b7d509665598843d7c9326cfd310ca3ec6f892aea91fd70338c1f588e308b4db701fd1f506b3e791e1ae8fbe03df020f3f28a94b8a77ae43e3bfa6f8603c60da60d07717d71963bb68bbea3e9a039df5b29b96b2fbb85e03}
\pessHexLine{edd12184af7877b06e099dfb7a73b4daab4f4c9bb3e414e4385e26a7435a850681848ec3e7d9d0b39c01522f4c010a8af3075ec1e61f0015cc461bf0eb5af2cd466acb2d9d02ad37a141555516c3034378b90955c9745f8ccfaa29eb28e8359d7f49afd1da807c9bd51d6565503dd6dc2e1ed0bbc3ac91030fa85e5be1b72b051f9ea2bdacf01715afcb6d02ecf024fe65e2b18113e6a497dd23d70b51f6b836}
\pessHexLine{4a0e74ab641db523f32e28e9f407cf78c4a1f22f3cb942272e6ab42b1fd3a7a4b092aec8a238fc226c8a12cb25f7385e91799ff55b0f1fb88763c1afcd5e83dbcaac2df50fe65628888f281a2e003fe60fa61c2d3d13afa2673bcb6858a1ce43a9f8ef2e3b3f6275f163eeb5aa6c1af6fb87ba75bcea16e5cee6d596290c77d3b1c3221936c6dc85f1eeff2a08f178e73e14450a7e3fb2bbff0b504b03041400}
\pessHexLine{0000080000002100a18fd267bb0b00005d2300001c000000757073747265616d2f504553532f5072696d65486173682e6c65616ecd5a498fdcd611bef357541004268d1e6a490ec144e3c4b2468913496960641f321853ece6ebe6b3d924c5a57b16093002439073c902f91838400c243ae614f89a1f303f627e49be7a5b93bd8d1701890eea265f55bd7ab57c55f57a6645d266c22bdb5126c7246765513534}
\pessHexLine{3c3c3a0a7f15d7e9c36226f2a6deb47c783a16753dac8a895ce37f1837692647e1bdb889c3477113de8fc74d51c9f3b891451ede8d6b39dec5f27ede840f8be4f0e916a2c7100709de2f8ec56959d4e2840c5d2dc6bc83e7ddd8fb81f7437aafc8c795680495959c89bd199fb5ad695c6499ac4147a3a2cd93daf31ea7b2263e0825b21ea77135153535a9a0b8924d3a13d88d52d843e6538aebba9d95bc0d4d}
\pessHexLine{8a8a62f0e5127bd4a2a162e241b536ce584e23f371a3b7aef7419717f9b9a80a927923a6a2a24fc419c8261351897c2cc04bb3780a516d226824b262e13db9fdd1832704d5123987c223e8373aa3895880bb49e39c9e60197cd07416d207b984423328926933f0fb4ae09df0a07ce7d865558ce291cc6473467143b3a26e208a6ed0af9f849ef74b918b0a9ee2b352dd4e26722c1105d919656c187d2282a886}
\pessHexLine{16b08e54fb40f7bcadc7952c9bb7b0953261e28d64b3d780fa460df7c7e01db5c91476c291205a9431f6c1c9e1bba90e0d7a5418678de11aa58380216720f360ec3687ea7391d024ae8d6969aad5c52a4b65e7605d29657c1a7a7b373c2f8fe1863286a155f80e999743dcf38a52e4548ff191d05d39fd6da9c5d57a4151df13792dee4a15587b74afe75bed1cd02358043b8716a9d036b19e66ebc7f4495e2c}
\pessHexLine{1072b2d1611712d40215dc33d3927496d4d138ae92286be822a707b44f579f7df19cfc34c7d79cae3eff1bdd0cf0a864a85777e8367d440f02daf708fff2b02b2c64612081a003040f28d2782e28851d999b3937315c7dfe155dbdfc2395f8ffe50ac5006fad30a26a41c7572ffe44f7254cd4842c371a1779dd9ca865710aa6de622622b5f9a4452042113a78877c0609b547544ca2999845dd0d411484cda2}
\pessHexLine{00abd31fa9b05b7b98eb4069a08e1a36559cd77a9f4c6d92cc13b36d51f3732e22959d691e5875a06ccf2fcc920781674f65d817f055c41fc8e5a892d3142b485340e7340e827056c25b8842a501bb55bb2ed0b1e420aa12b54c5a41e229e0831313d18bef721e67483e6a0a0b023a6d75d6af60482fa494a008df62992702ea838c2e4a1b50172dcdd5f7af9e9bc069e947e4ebf5af023ac072f7f9eac52b15}
\pessHexLine{0d7f277f4e7bd406611e37ef8e6a170ac8f91c19eeb0bbc3cb5b317fe4e978619a19d32893c1ac03c50681ef21aff9c589e7cee1604b3ba38eea76c458eb97d8db44161f899342edf8f25313b62587aacef4409db07b663f6df97bab326a6e93a7ac434046839cf5757c2a6b7188eeb40eccf387172b86e9c5a5b31220014186b8c7f762d4c03774f5e53fd392837e40a9787af5e56b263619c3a9a015e2384a}
\pessHexLine{5de871e4ada609282a2d4ce59592a8737043242871e2e9800b4a8df21a535b33dac2b83615943c5829accf6633a8b5c32516b1deb04f2e3af067f16e25fa56c0cfffae0e0cd681d224b9f1843ea25047257f5b50960c566c3408b4096f14db84f0fe37b47ed0078d77a98c9304e54a17200b1d598cb66180c7126f001a20807cb409a6275122f012a66b2b3c73349c2acc48c4c44a79c042d830436d3aebc29b}
\pessHexLine{b04da91e78a154183bc4736b2daafcce5c0cbb0843bf677098a340d00e6cd9d0287eae04b3a8be77e0020604019088d036e5620a023696f249c4afc7dc01a465988bb7828e4418757f45d89d2d8281dac07dc0ff36d9812b70cca3f457f87dde2d6dd8d17a5a6c16330c7ac9d3b5732414047e2b73cfdd59b47a5db7b1188e3f30b508f16d6b0a8d15f775a8efc09d2b7ad572f4e2e93fff363896f67d79c074}
\pessHexLine{d3eadd6aaab3efd40505d7f8d310b5cc016697b57de361307712e7d7499c5f2751276891a3013eee5a54172d1d16dc40687169bbe5fdfcc424797abe6ec2b82c211eb60ac569d3892e674f27120c0603b8b9060cc846ce4577a818e0619cb589021439cd1927326e7c25b71a6aa073490f19bf410b7171f9352cf4f8ac146f3fa763a8d1e02b5d7e7d02a4c30256af5efc455bd03f5dbeb85b1459a04d6bd2fe}
\pessHexLine{e59f4962ff095c2fb941c909c31b89ac16747399027ad768d9b8441addb7aaa12174832a676bca28d267e65c6310ec917b387d661a5ba5e533a8f6cc45789b4f8a2c31b4de5a5f8bb182313ee2b9ae9223d608a395cc852b10f188abc08c6b047fe091228a4c19a09f73efe3bc6c256a5ad71648d5212100317da66c67b6e29d9fbd635ff169cfcc2b8e4a4c35681f8b59d936310f879df177cf8d83663ccde2}
\pessHexLine{c540cd6b5c103036635cc624027e8161f68cd8d22e2a5acdfa205e907ff9daba24e8b8e4f5091d3fb2bcfcb44f4c0de205cf9c38c542a84e386203dfc268e91b5e5d6795d4abcffe1a384a9b2791f608019739b2d1eb2e4960abcee4a1339d83628b6c3d2c19792b09dee5b025d7653b1da7e34e076acc11cd305d7e5383e8883de4f07cadc2735815c0f3e37b622c1376d6b0425e1e9ed8bea563f2cbd7181a}
\pessHexLine{78ab43c0b16fc30b0473dbda1c9a6ec51cf306ad9ddf18491d462317242ba9037654081c43188fd122e86704046267d0f1fc89618f561261d666ec8741378c47483da1520298a3a3ef315f9ee8b6a37bdbc00d08df99987d30341412c834a98a19deea7686a5aecdc6d1b2e3d26e58eb3497e62feb930d85b26be2b23626364da26b0f3b25cad5c25ed93a3065d3ffbe9da6f35d6986d637e0b3413facc78576}
\pessHexLine{ca4607da958e1b411fd57ccf56d66b6702a4efee1414d8fbb7ecb934e4071b76d9102c6a1c00f4e6b96e820193d25cc095b1ac1612b296b757e9595960a9c6808cdee249e79ef2c9b571a39ab4dda1a38365c7d8b26b64d123cdb71f5bde486ca2b6d9e87cb03dbed81d9b4c73e20a5422e75c99f8c3f52fe6622352cdd2129bdd65c81259fdadd3a11b8eec341366c2bbce5d91cce7ff572ed3f447dac04c7f}
\pessHexLine{64daf5236ed76b79ce375347f43626496e368cf9dfb8a755513d5ab9d553c5f0a6f5fd9d35dfaf3bab4e8b851e360ce9ca44da2bad6a58f22fffc5f2a0bcba0ab35dd0b66c5b77fa5a43e477020e2de1d5ef3fe593a4477c775679b6013f66e042b333737d34db7ae5164d57107b55cfad5151a3ceaabe87e1e4e302c7a16951247b237d71cdb1b7013698240289ae36171f6ee84b3f3cb1570ebb2bd1753720}
\pessHexLine{be1bfd8e1f89dff11de490b986eb5c660ad45c7cf5b74f1f76dae154bfbadfe6aa0d0cdfcf3fe68670aeae09030b0a5f187e17e7bc09d2636033424954e23901f8734b12f8392d3a2a20e2fc23ba7cb5ececc85c5bf30e907fd35cccce59d7c5eafb85cd453f7d68328a1b75ac1b8efbfdb70bfd76997d86f9f2d54d37fc5dbe0ad41b668562b6f937dc86616bca9af544c653ce2bc3e9ab8d3fa2db3a0dfdae}
\pessHexLine{3a78cb596993fd88fbde9f42eeb007ceab3faf851c9e1f585c50d72f8fcd1da09ef97b90d1c58c736086914a6bbfda85085fb7489a61ce20d3bb16380f6f296819aa408dd4333ab6525440f750253c4271e5bd098f20e8c88736e16d65921fdfc691fdaef318a9ae5efec351c317b0cc4f9c65fed7ba2f58f760f52712b41e5bd2c37a7227983bf9fd6b989ec6e5467dcb556ddb65e3f926c4cd3796103b8572}
\pessHexLine{a9045ebb69484d001b6eadbab760bb8ab7ae00ca2c29bb906b81c6aad439c1a291d93b00fa1b7ca75e395a8b931e4e73bb62b07f53b1f55c28951b82e9bb5a52ffe8861052d807bc03b401c100577c06462305403a9c1498ac4d4813b1d8e3e59a46a88de3b4df02334b91dbfb5b3d2bb93b5ef5b329a91f4beb9532a67e998f2c37db06fb447a9f9d056dd2017554a58b25a8afb53b6ac161ad43e00edeaeff}
\pessHexLine{b10006177ea289a5e7df4cf70d2cf6298b0ae3a248864ae7c9b2af81ec15a875e80cedb96cddb235d5f058bcb6f1b69bdc21f92a24f0f3357a72769806591ce6a29a9e45719244f6d04b5962cba1fbcccb632fb5ff0696da74e7a19abd7eb9b866e72d0e5cd9ccfdd8e9ce563fd501c0565445724714743c64d4ce3399ab3fbc70f24cab72c056b33fe572d884997bdc31b4b03ae9116855b29a6ef2dae30fb6}
\pessHexLine{87aeeb40955e9e27cc7fab7f5af05f504b030414000000080000002100eebab87707070000c115000020000000757073747265616d2f504553532f5072696d6548617368436f73742e6c65616ead58cd6edb4610bef329a6e8454a6825769b1c9c3a6812c468e0200d9ab43d18aab22697d22ad452e02e6d396d6f45d15e0b143de652a0ed73f44dfc249d995d924b8a4ed2c4810389bbb3f3fbcdb743ad8ab4}
\pessHexLine{ca65b4ae4e7295805aad8bd2c2d387cf9e4d9e966a25bf1066f158191b459f1fcbcdba30720a5ed6c8c4aa4247d18d9d8fa28fe1b1b2b2143918254f25c88d4c2ada86a4a834ee98287abe90604b9148b766e05419851fb680b9d478d8ca1412a15395e257580b559a1865d1279493b012e54ba5e7d159894fb893e5620e4a2bab44ae5e09b216031e078b8632a5d199133494a256836a27f0a0d1eded91fbca}
\pessHexLine{b03c068741290be9b948313ab20e1c922d4a283278d1e4e31945f8e20e90ef7223120b4565d7958d72a9e776e18c3aadba5a9d483e4efa764e8af4dc473d81479896396eaeaadc2a32cefe500011c52c4a65f07121309ba80abd414b55105329f45cba804529e1ac28d39d1c3dcb315149591858c8524ea29d1b51a4c54a9a3565be5bd9070555b6584bdddbe0100761706367070e558e89e9970ace162a9750}
\pessHexLine{ca043dc13a01aa28cf014b4575259109a033a9ccb892df2acbf6617404fb70f1d3ef63fc201b30c207f8f70fb776f1f36f6eb55d8c007e80e3291cdc85d1f134869b635e514bd8df47f3287b701757e85f2e2d58a172d83fe81a3d62412fa532d8838b5fff4415935db8f8e5aff6718f1f79fd9a7fc68d3df80e356055b4d700300a65d00fb23ad98ddde71e5c87db632f2b73236134b41fa1c6a2942b7675e6}
\pessHexLine{4015a467e4d23c90254c1d2b1ff562e40363f4ebc0db762a26992be028ab34a50d1399ca44a5e8d67be4613c1e4f5662dd66a2d51ac88fa90427e728a5745a3173d4b0417fb9801aeb8487ca2ce7c7a4d086f47045d5a22deac9f92c114622c03117ef53b8cfeedc6dbc354879701ce62d86458cf6a6bd72607fbdbc8a62ecc101dc469f5c253c655c596e389c42e7e7fd98c84d6f6d46a7a7f501641e3b5399}
\pessHexLine{a1ac40da9ea7c76225e7c2f5fc975ad60424ca529c43b576ad8f380ad8bb43d64dbf27b91465938aef9fb824fe58678f92477dfe0dde2848b6f78b228727032b9df677fc6f9805f85b43049afa4f9b5660800cba1e61329d8e8991f651f648df7714ae2113d8ad75e76e37ed6ed0b4acb2eeda36c69136419c636f08973ab135a0d9728cc5b9879d85433e5e6f0c2007b75c41f052241a76726f44121f621831}
\pessHexLine{80041c77dc8803cb53a80c6945e9593f766e912b8f9c1a46bfa1533e3cdead70b9fb09f5f78082cde9863306bb4d2028a4481648e26aae4e70c3358348536c453f0e60f3143a910dfa69f81800ffa5e9f09472a8343dbefb05e8713f0cf88e1399c7507bfff1cab19ef2a586959b9c62a30f5d6348e4975c60612f90b58156b824e200283eea0614836ebb6ec0539d8b4c533eea38dc9d84938a8f640835ef08}
\pessHexLine{916d660d9df2ccea1ce9306b7b4735c9254e7580ebdc2f9cad7ef35c59aeea9befdadbbaa89f0fe769a875fadef9f9809be701f61b8df03c92bab068de2555b644ef718fda8d07e152221c35aea455495cd0be09b83780ba2349d7e50368db6998a8c8f591bfee0fdaa9d7c091dfa3bbce0c8c987cc6cb30c3a0635b770f1f46408f5ca127457688d70ee3799ff04b33190d2dd460db931ac37b3cf6462848ed}
\pessHexLine{8c74c0e08d93158f56fd15bd3d84ba49c7c82ba0befea43fa35cf7ae52afd70ae97b7d86bed3a18ece16e394f2ed99761f6d768a71e49a9b17537ef7c03c37780d41161e8b43c6893b57711c4ed3843d6a7306d6d75a6545b98275919feb62856f9150e02bcb02591e70a3f35a8816db29a7fb6e48b86367185edd787b4363dda8fd887d8bdec4ec1de1ff3a81b7bad96cb2c0ef848ba48bc6996f31bc938e1a}
\pessHexLine{991525b887ca518860e4c9ddbac0e44377b34f1798bc33375836c90dbb1b19d735b77b2b0eb73c3fa273339c1b6af74c8d544ed4d018f056e7ebd1ec43baa756f3e6e608b0d78dcc894f41588c0805d3cb50cae8ab134811c7c1e0449b3a47ae2a898619a0f4834980ba52666a13334da3763f93d8c2931ee370859225ff1c22f9e7895397959af7acc091a5cdedb2ed427fcb10e571d8cbf11603ba62759993}
\pessHexLine{7f8378b859a33bdae2212fba71b2082d2b5eca5a2311ccc5ebbf3766628b7b3436c588aaadb41af47dd6086c708ca7bf803da6773cbed6c40e74c6431f9617afff89b9928ea5f67c2f2d031ee214343c146460d44dced2f110db784e3bb06cda40acd7e8ae479cdc58be486d59808285aa9172dcd1d70d210ef4c66d1cd3be9b8e3e963dfad872d48179f429f1c792f07af3d698d89bf43a282f994d828cf4b8}
\pessHexLine{a4adadb73950582729d199de66335f382b2d59b813af6865fba72457680cd2c83ca3207982a46395ce8a3ced5ae10d3714d47ad7a4f789b0935595931efa28d57c81650d231fa3cf782659b89e7e0b80c75de07068b3ff771c8fb0b74ce7fd540d54e55ad75f47553597048c20b1bf077ebefb0f504b0304140000000800000021000bbafbcee90b0000f225000020000000757073747265616d2f504553532f}
\pessHexLine{5072696d65486173684c6973742e6c65616edd5a4b8fdbc811bef3577410044b8d25da33bbeb436c6de2786d2483c9c4f02c72198c3994d4125b4336693e349617018220586c72ca658fc1e6b040925fb0f7fd29f34b5255fd603749f9718d818124b2bade55fd55b7f362d5663c28db4526964ce4655135ecc5b38b8be8452572fedba44edff9f242f05d7ff9ef9326cdc4223a6ff305afbe4a7951eda3a729}
\pessHexLine{5feceb94ef0e107f993449749e34d18578cb83e0d797fc4d59d4fc8a69f29a2f1b51c820b83ffb59f073f6842d0bb9ac78c35959647b59e422c966c58e57294f56ac44fd5895c80df07a5e54ac4991f09657b3623d6b6e0b9689ba6119979b2665d7a7f39357dbeb2950899aad45c659dd96652678cd12c94013d0403481c78098b3eb17ecf19c7d7a72747a146eef1d4fae51af261152c80d4b50420272ae4f}
\pessHexLine{af954a7514803fd8eb36918d689246ec3893e4a659437e6242966dc3408d5c39e6931a56825d2b663d08341c3864a2d947c1ec7e10c8043897c992f78273063606415172c9ea257cacd86fc4e60f25af92a6a86a74e50c1cd9d67cdd66d64a56977c09ce146f1374382bd68ee4a6604327d411032d487f9e2b3b9f162d1828373151c7401a83b3c21b76ca7ec9eefefadd8485e90d7c3d66777ffb81dd4c0206}
\pessHexLine{ffc2b486d8c3d31b760484f7e0f39ea63861af800a5e9dd24fcc134f0e0b0dc59c2df6c02d4dc0b369566c4e60d103f698bde44916c16fa44415fe49b4e629e859b370b167b2a8f21822327179c0826eb99264ccd0ace6689bfe7ed4119f587d18ab21e15921b33dbb44f5979017e89d29b3bf8a357c9dba3add5eb96a9cf337cd982ae8245f1df011c9049f767a01d941e5948c731b116de39c942b248f338e}
\pessHexLine{eac0b393819bccea05c462051cdea9967e1bde2875fcf79d3e0cd2315936715eac62f40d0beb14c4778c8d928611e854ddb24bd031aedbe5f2ea112b72be495cfdbc78833de4425807a1175088504da8fc03a3cce3c3864cb4b136aec94707d6799bac562ead849ed7d698d3a90dfe4dd553ed46f96adc4b0f8800de5a17282e585d2f919193aa7e998d27f7a828e266599702a96c9f884a41f5ae8a12a83036}
\pessHexLine{98c257d81381da2edca23ea763793baa8a97beb3835589293161f7352faf0a5c0e6ec625d0eff72c84bc58895d2cd6ebbbbffc9985799b516bc0085037994ca2bcac9cac020ae48284b0163f8a752c0b29f926aec4266d8cdf697994f183cd60240fd059baf06999cc844c2ad17499718ac2d36dd44027aeb567fb913a0d6c73465550cf9a676b16cacebb32a2de8b49004fe7c00535d1e468320bf141d6502f}
\pessHexLine{a732332ce64c4e269d08fb5ead75a484a9d4cd58a2488c9823f60442237bfdbb36f48a4cf723e20c5121b552e9b4c85bcd36d40b66d81a8c4d4c1b806f6029d57eaf42f8ebce15739f0b3581b9ad2a58b24cb22545c531643e147fe4355a67d9f8d2be50ca51c0149bea49a5b7b99f7e9ca0aa96490c6b632433dd0f38c5817ad3f3ac9341b4fb3f039025b96c7097478864414009d9087841811c40082bdcfa}
\pessHexLine{6b047bec1ab1928133b8f3aff85a115a6ee1d6addbef50f6168c09b7649132f01efb2ca0a5c4e925091a598706fbccb7818f356869bc869c2f2a035a1c46e40847c616bc75fc90c2f20a7ea84f4f33132da748bbf5535f9b29391d9c853bb5d915b1e141031fd553ed92aea19e6e18af4f4f1cedb4665629dae50e98dda105241f14a2e6e4e5bdcd07d5889c3696f13504b2f314e4dcd5a8456952c72a1b3cb3}
\pessHexLine{940107d09a6b73679beac187012490fcf4a30acba517852bf5a66b1a5e3c5187ad2960af03c64e232f3df0b31d013fdb77801fd57bb63e36e92555e83420dd3e15c5c46c0bde96f2fe78805067196e71bd4ab1e58f723ed72da095eb225bf9a48f6c57b3dc4e4774501b5a68e4dfb8f45003230a586461b47838b1c9ddef481db317188b872355605cdb17e335d894f2eae07a37f7f492f7159505a4149cde56}
\pessHexLine{acc628c9e0350c65303e4a015329cd97d055691964b59e31d90a9e0b099c54c94cd9864b1cc8a0c38233b0075397b58d95c87090f38a8b1ea80e09da84233379446c562f7461f61c0629d72437dc84d269c417dc97f45cc89a1b59ba7049fa165814ea6daf2de0eb588fd62e2b7fb12698bbc9e0f637a49b92a19a34468da7ec7db66ac9570608a91c1632e6af750d8df7aeed64cc0c59acdaf21d569cd3fb0f}
\pessHexLine{8b8261361e8b9e748803c0b76a35221b4304a2e9ed41f70191f69e8912b153e894d4e81bb99d4c07f1bb1af3091e10a05a6507ecf06bc9eebefd96b9dec187ca21f0eadf48d02bbf11b8a7b87c7c42232b3237e7391a891f94e26969f9d3b6381a26a47e0fff12913fe868f3eaeefbffa469743205bed1f1ddf7ff1d09e0fb3da562f9218e0a583f04c837b4369b309396252433fc6a12b9e49d3a3096f0bc84}
\pessHexLine{39d7cda973fbd053c80b8cece79e5d04745a2c659742e5b44bba9948a9073379376ae3de592cf0a00cfd5882134b70210d33d2f5b0f3925c8cbdf6a939f9eb5aa73aef5b27b980566bcfeeb09bae3868c7329ee7c927351372c7ab9acf16ed6a03962c8b0cfa3402468265de399665ae1a446c690710eeeb96ede8fb0f7f8200b7f8bd8508fe8bed1442f8fa4c51e25b7b48b20384df4e2299344f16358c3858}
\pessHexLine{c667c0eb420daa487ba1a79f8bdef1d8056c68676657a5e2273d0cd6ed2578d44ab106c47296dc7a3184744eeada8cdbeb564236cdbf00cd7f0164d10e76323209cfb676fd676a233d66f741171fbcf564f75d8722114c401c3c6502478994f408fd22dad28b49047b387a58fb31bd08fc03183fe1cc390a1d55f8a98384828e5ff3a4ba412ac571adcf8ac753eb408250e70091722556f0a01e82fcb1c0a8ce}
\pessHexLine{d3ad1adb18f426d99d8b3cfc6c04d51c75f0eaf37ee9e2cf77cbd5ad9e4684be06c147824b07c3d503b4add5259a31104a2f0c0eb540703e9c9eb6eef4ddcdb87dfd8e067b4dda5be1ba0d7e8d0d5e13d57af19f0f86159cef03f4137015a4e88bc01bccb11dd24088300b91613729e78389171ecdccd8d0ed29eeaa38c3a1c85b9b5b68ecb1cf47b26138852881818d8acb22302119d7045aada74998e6ba6b}
\pessHexLine{e56608ec29f4983cdf29b6d8e33115a47f4a66c070ee8e79e9d45bef0d7aba978e4cbaca207fd23d649db50ffb035ece681c5f2177a8ff6501fb68d5d2ed13831d755fb35b80fdb07125c04af2041a064186856866ba5e2913bd66a1b9c5c3938003aeeb1f5b84be1b5507a66e9063b2e6e650e5b8df00b009f542804bf3e1911ad6293ea3c4aedb05ba325789e11c368623f1cf612ed2436caf2e6d49f55438}
\pessHexLine{ea1b64551f78c83dca52254a659b4f2643c33fa25281537a3ac89161c9aa4bb23ac9cb0c6734bc206bf00d6089157fa35146b75dd0dcb71215c7a9cf9fe29eb8935528d4706546b0ae01e028e1cd188854000709dc80a7cc85562e527fa4419388447dd61058b292bf4a16997fbaf6478e232e4934e33c490639fd19ef4955257b92ab4a722079887d495e5ce14decbb2d0e1df5b6934b71c5e6d6575b26fca3}
\pessHexLine{b8cb8e786aa8fa03ca930691ff7ba4ba127a338bf202816a703bf18a2103074284dce285f4cef7eaf356529f887ed7bdb6c2bac214b2a90a907de35cf1087fbcb63319a901d2f04a82a0bd45c7605484378261773a8c00ea8db17774dafe82bdc134822d4a4c062d4f234576bdbd9e61a25386b35505c8b14e1a51af0da83e08a3376d02bdafe17ef35395f27f05a4dd8c1a2269d1216937997d3c3d783386aa}
\pessHexLine{3370ef3367ca021d76d15a640deeba4a9497de2058ed751f2dbc9bc2db053c7b16893cd9f8f97bf7f76f7afe5600ff399d97d50e0454195eaae1db9df4040c73f057ad333dee99a115265812a8c657e74a8e7a37bc7525d93bb88aaf610bf6bb96191862ab3b9531980a913a9eb25fc5f8874d0b39009a50e5d40b36fd0f0b68617982d95bd5a6fe4247611507d2584ca213c34f0d246af6c06d54f2f82daf0a}
\pessHexLine{755dd5eea27a9fe7d6db748a83eea62f8f211ffb401a2fa5fc299b1c85871c5d177ad619db3dd473156e1777dffc0339a9c34c6570e8b2ccb83a6dc2e84fd46d629c3526a7c7a63a1d0a75aa9435b4917e88e5e6f2dc5c0b8f17194d8a57fe250ce8dbec4bae1486b85fb9c064e4e67e3b7a8fdd9d410cd14a786668ef1fe4a17d82b7c4fab2b87fe11b8edc96a3ced084c1f85373d81f8f94bb7313ed08d0b7}
\pessHexLine{d160667ad1dd3f9bc9f71221cdb2c8f3debccba13f8efc7fa0ff01504b03041400000008000000210049ed135edc0800007719000021000000757073747265616d2f504553532f5072696d654861736853696576652e6c65616ead59cb6ee3c815ddf32b6e908de491d9b197ee7627e9493766a06ec3480fb21134342596c45293450d49f9313301b208069d5d1024c87236019200b3cfbef327fe929c7bab48}
\pessHexLine{1629d9d309b231c57a9cbacf736fd17991ec32156c778b4c2f49e7dba2ace94d5ca7995e8417bb7ca1ca2f52559477e165a973f569b133b536eb0736fc2aaee3f022aec3b7faeb8740bf8897b55e06c12f66ea765b546a4e6e5da5305198207872fc93e0a7f44b43ea562d7775bcc814c55976bcc2cea2a44aab6b4537ba4e29a6e42e4eb0f7a628dfd102c225410079a98ccd5a91aee8eaf2fcf4cbe955489f}
\pessHexLine{c626d1495c2bb23015c5a5a2b532aac46042da34588bddf29daaab307879adca3b5a1690bfd2b5c0e571f94e254f69cbc6a05a556c0c9e30454d4b0809a4c51dd5294bbc2e4a08998722119485929a57358264baaa298d21494d7981df57a747d3a3cb2b52a62eb5aa42e28d2f8a2253b121b143c0cbaf2e3f39e92dc2f96b7dad006428de25da9aacd8b26ab0285480d758439e2fcbf80ec7252a7b1a2c747d}
\pessHexLine{bce4934bb5d246e5c0c49a84ad5d2c65ef93ac28b662039d5930365ba5b6319b8d0a786e2de3b0d7f193203071aeaa6dbc5474f9f2ed5b1b349fc555fa969d1604895a39fbbf102bd3684a299dd1fdefff32c6e3355b648417faf75fddd8794034e2f1d0fa74744a5f523a1e872bc8f326ded26a07dbd0f973ac3bb012f8c7584e9fd009f6e46efd06eb1d1266ea096dc656b6d63915effc6fe49a76128d7a1a}
\pessHexLine{4e1be8268ede20860ec033ba451d795230acce6a558adc5a044fd45227a2dffd1ffe86b1f084eedfff9ddad7537995f123f78e09d6766a6d20a6eaf0bc954e54045cf92a8bd7157d7361c5fcad2fe6fd777fa2df2849468e4ebad81fc111dfd26c3ea195c0e014f921c386cecec854de9c77a08169643cac54fdf9ea73f382b31ae3889bac52ce98c20176836f485f0471ef541c6fedea1d321a38633aa691dd}
\pessHexLine{1b16ab57466c63f64d6dc2eb381bfb222412e08f79334308583dcfce7db1a7e2690920a4deafbb889dba58f5dc6e5afbcdccdc46f12b2dc20441cdecacf25e564599326bd0632fb96c7ef443139911bab5e764d3e1683f6f58f2c51df657a0729af91013d1d661442e01e68f4a85474fb051ca3f5331f0f4c7e5b4a17c64c3b995acbce9cbe5ce9a632a8d512d52f5150e6934f4153c1f2059acfbeffe48dbe2}
\pessHexLine{268a9364425cd0f023aa768ba858b1fca9878cd706b94d3346e35d0c91a9881fa55ea7e01014872257eb780c0c40984c9b98ab4467b22ef9fb066be36b400f03bb4cf76cb333ab224b3c5c67af839e6bb4aa76399ff8fe77f8e9c5f4042cc86398798f9949e7373080580fbe4bab96685321da879c390ef91806c016a787c49f5361ec7945a3dc1558e75e929d340b2c1d7702320a66d1191fc871ea4696a84c}
\pessHexLine{9002cb74da1489160c65ce0d58a557ba849a38f381b0e5a81df12e7ec2937c0ee8c087a8638800049c366203dc527acb22c9aedb7617cdd2db79bb55460a93dd39a7c07a110beeb20b46f25f9d3c3c3277005d183572b00ce2c47e8db242c11ed631f6349547321f428a549c3376c91ed38cc338df65515c55c5d2e602bf8240f3ee2d53ab5a86e6b4abb823f2e2995ba6874379c8c31f1fcebd9d07423ab7e1}
\pessHexLine{ac6ee14ba76913ecc2ac2c4b44d138aca17ce56795eff1f190cb226d222f01bf9992463be16ae428d54206528899daf425de353d73f16cb92dd51b193dc2c6ae32b339347722925b7e8eb7aa732d11cfeab042830d023be91216fb7f8683dc942320fe0dfa41426e4b8f7cda5de954b8f7598f001de010265382029d6455e2e2d8c6a0e0b6b0fa7571d36345dd206575c4601c6a2c4e0bf2742899b6e737fa9c}
\pessHexLine{4ba77662a5dcdbd6edfa0c34eb99dcb2fd50b57a204d54a96c45ba657f7bf8442a40b55b2ee7dca1a7b5ccdb789297160cc71dbbe39a63ad9c7de1b69e51fe2f45688a88ee289b836ae304f0caf79ef6485831c0a8cbde881fb6426dacf79ab440ac7a5b11492ecc7c2d250ff5b5aeed293e19c5db2d58ada5195766388e3863e5d241f7dfff239dd01e1595ace0847e1edd7fffcf8f476a3d7118b17e10303f}
\pessHexLine{00b6390cb2e9406c1c1ef00ddbd0eb83fa6c15e9d58a99c374bc614e5be2304c1c8689c3f4e8c11ad7b2c38036517dff4c1f7e30f6bed57a9c4b445dee98b6f0f6e15f4ddd33366517285686f564bb4d36d008f51cbae2efb62c12bc33d2c042cdeea6624a93ea2fb343b212aff4ed73dc2a0645ce76d591fa2a8274fcb4096677daf05fc615a8afc197cb3ec7090892cdefacdfa589083cf712945d823b7924}
\pessHexLine{17750e6fbff5ea11a16796edc02e7c9a4eae137e9cf21fe36c32eac3c39d91ba8501aa08ab23a417fc39b6c61a626e1867e37004dd33e7a68b828d4b2e3f9b1e095a3f6c6d19e12095b3c2ea2ecf1b830dd3a871d610e360b18315b87a19cb0d12e7e6d2376797183fe26fcf53e256b6ee067f1a2406e992a7bdb845a58a13ef4e3a327e733a7637c7c145f002e35c967165e2dfee82d1bf72cabef14ccf41c5}
\pessHexLine{1aa580ef569269988318eef2498affd88b18963669d675a3586dbf2865fa6b6e83ac38ae41edb5a734eb0498076da72a105da7ead9b05b3ec1028f98ba3e707117b9b431421ee74e8f674f9f7b739c94677d0db1c0ef4467a96988002e93b6ae73467785c54c59aa65ed7574ad9dfd9b6c6371fff2eb4ccde120dc25e20cd8cb55f4cb4e5aff7ae55557d71176f8ae1b1cc40d1ba93383ee524dd02d13b80ac9}
\pessHexLine{071ca06cded4b43fce5212b9f9dcdf6db640fef0c340a5f6362420617d53207ff6908c7f7966ef0ebf3298ae79b6a5a0b7c01602af6cc897a0ffb52c08fd4da85c658f97828e351aa7f83ce01af0037183d659487274a87660ead44a575af1982732c5b5a941e676f840c0b1a4586cfa6cf2d1eca92d715aad3f82335b167357bbc963ba964efc7e3a39f745a64876dbfe05a9efde7178214b1a4f7a92c984ff}
\pessHexLine{6908dcbde12fead76a700b9253a2f6a353d47e6a8a1e10abfb9af4b05ced5724f9ece1ffabc0b9663cc86bf920b307531790be825f3da0eaf5cb3d0cd6a826e3e5cf3059dce514a30dc8843f6d3b3aeb3a073149732cc8a14cb885739e38e09d298a1c849ff4e4b3fb40963dcd91caca24073f84ff07504b030414000000080000002100b086cb44ff0500007a12000027000000757073747265616d2f504553}
\pessHexLine{532f50726f626162696c6973746963436f6e74726f6c2e6c65616e9d58cf6edc4418bffb293ec465b775b64910080552d152909080566a250e517066edf17a247bc678c6bbd9964a1c2a54380112c75e10472e7d051ea00f9127e137638fd7bbebdd24e490ecce7cffbfdffce69b142aa9731e04653dcd454ca2285565e8c9174f9f4e1e71a9f9432137f6be6126cbc574f2881936f95248b32cf9e4716984da}
\pessHexLine{25f98cc546c441f0d919bf2c95e6e7d4ca691e3bb5e0dec17bc1fbf465c57546cc185e944687a48d2a4b2167213199502aa4309c741dc75c6b6245998b54c4acb1705171532dbfe36296990b4a559eab8526937182f39ae5142b692a95538a8d13ef84948c7948d0ad2b492c98f30a367982155de70689143c11ccf07c1992aa1011435e8c5217a990092f397e49e30d4e82af8c35c784d4943291d71527648d}
\pessHexLine{6c85c997c4345d4825f9c584be5555c172f1dc25104208817a95a0acd4944d452e0c1cebba74f52ce19557f356c1d6c4e66716eac064a24a344d558d450697d09ff364121cdc0b02851849c7f893d043317b5cf28a1955e92090ace0ba64316f1afec43bd568d7e74dbd5af575400448215645591b36cdf9aa8d735609b7f2e2dd5b3aa16740c69d9774d68284debd3d0f8284a7d4eb158d7c2b4ee86bb6a051}
\pessHexLine{8324c88ec758ba7af5275dfdfc0775abeedbd5ab3701d18f7418922d269ddea723bfa055c129b24b876e49d25d3a5ac9f93e2d1aef6ef9ce5a403e1ee936fb369ce9cb012ba366674c77216e7f6ee3c52b0701baa92a5ef4e522a84a3edb5ba5916c0a854f0a9f565b74e2c239a4ab5ffedee11c0aa7345d420e60ae5d1bb13ae31218013671f820b21026737578ce2b65d38f99e61a1b9f7e721fb9554524eb}
\pessHexLine{82ce7a1ece9db83daab02632e8b848bc5e6bd095b6ed4b03ffa2ce37336e6be897ad3c12854df7a9b5d275a6ad3fb5f658925c63cf577fdc69128d6e134667a0d7c05627d27511b9edbd20779e4757af7f470627580b77c16b4ca774440783e8f26dccd89c5366bf6e048e58b05d2dbae338b1d12917c83984c9762417124718cd19c422146e08c426279bd21a22c39d28b4890d21710b7a1a77cb500a6ba677}
\pessHexLine{c06f4ff210bafaf52f27e53c2809b2ee233a24686a6e9ca285550296acc4340421fde6f72c6eb07fde79db0442b3d3f408c23665dc4bb3ea4105a4a5b524e32af86637539931627556e4aa591da7ba96dcac439b9bb4c87865e9aef587d0069bd549f8a3b02ee85707e42d7c3684edd24a721d7491bf3e6f03b9515786ceec78ad82a78375fd1e38f1f08b3326677ccf95001bd1cd60ba1792db322136422ad5}
\pessHexLine{22b272a163435cb3c0d34665fc0c74abcaf409665f996ec236fd7a0de13c5c6f612f817625ca79640dedbffd875cdbbb6cc51531cbe360d78d6b4507386843d45e812df9fb238e6b2f77213ac6b3e7523523c5f065a0506dcf00bc886a29e6bddb29f2e43640c8187c0fe881249ef3025324ab96285c2c30bd21313fcecd95c06c978b42186d87508649552f6149614c238c9a3946be596d0d4c0803df66a901}
\pessHexLine{285e458db1176943302f6994a587f8dc0c07e9365e52d7e43b343ac2f0d37e3880e078a303d71e83612e6e38306531bca6decd68e426ad154721d2f186ebee9e760a724ba80bccfe94b5ce224c1da6fdde71269df5ef789da9455b8995451bc87489e3a88511730ce2a891fea1d36943ea33ba756dcd0238f68f4a5b612ca4a64976644f776bc236408ebbbbc29ffbf34d767718319473e461a77dfb9ec0c48d}
\pessHexLine{69bee501cc54ba4ef116e278f8001ff64e691f0af3b5f7c1ac66159386f3359c34471562512b76235a6948259bd6c98c5bc9e38df2b50d193897ab99e7d80bdfa30fbad37a1b8e5a23a1356e3cef66a1d40a0d9d85bda39decf44babdf6bdbb56a1b20db8186b67059b9c5eec71f7eb4af056de1b1333a5ad5efe8f8e3ad0aee1c23ff5ff911d7ee06b0b2cc975b50da713d74f3a67f3cac8d9e16efcdbf022a}
\pessHexLine{3caf8d7099c74c4a8539cd3e4a4138dcb2a090733c5292f6f98ef300fe91e8fd00badba733d7917f4cef057963f7c4bf37f1302e7dddbd3e4af7fa27ba0ce9df7fa811bf74b2bb9e86a7743834210f99b811f261afc7c1a80a94b3cbebe697befa75e45da5f98d8696ae2436003bc300d15c26eed79e7f2cfc07504b030414000000080000002100e63c52ec4c050000d01300002b000000757073747265616d}
\pessHexLine{2f504553532f5175616e74756d41494741726974686d65746963436f73742e6c65616eed584d72db3614dee314afd345a5c466623b71679c286d7e3c8967d2a4ad936c3c2e072221115312a001d0929c66d74d0fd01bf4025975df03e41039491f40422425ca8a1a6557696c93c0fbc5fbde0f9cc9b848192179314c79043ccba532f0e3f1e969f053418529b287274fdfb0c848f5586a432a029aa6706ae2e0}
\pessHexLine{158d0c8f82476f9eb088c72c78c4cd30a5dae0caf13457c163aea2829be024cbd3e065ce14355c0a1dbc8ef92521df9fb1692e353b874abd4645b84fc8adddafc8d78016c4962382b1a2790243598858c3482a300903d45dd014b222353c4f395340450c28192d5184bc4a984622c53c9f148e4d315328c1e24aa81c594fbed170c9141f715cd7091f995b348ead3c52bee96268142a844866394f99d23bc045}
\pessHexLine{9416311763b8624aee5ac51a4d4b902bb5abd61a86526710d1286124e35a07f042021dea521855dc2419430f77a3f2a4804db9364c44ccda2a15cb806b28348b03b27b8b104133a6738adb0b317a3817e5e24464ce840bd129355da1ea0e5f19b56115c55248adc34a864e5810cd4c28731b3cc8e8f419a3ca0c19351af6efdeb61f422ed1593a4c19bcfdf01e8ee0d52c67efe0ec19d5895bfdf0fe1cce9c19}
\pessHexLine{f6f5f8c22e10e2cfc099f343918663191639e208de4e50c8c7dfff7c073dcac7f88c06214f1f7a69a241e18f5b0a7e6623b4132ccda44f003fbda850aa64466a1a455d947054d27ac5c158ba1d2fdcc940de7e80ab41cca254079a5f31f8f8c75f8e136061e326ecdd851b30c19fde04769d04543380e10c190a3192690c0d75b8a811d506ff0a36359070183c70a2137ac92019d31c0df79260504a2d9d435d}
\pessHexLine{fdbefd5dca0799b13175bc5e24c03f7f63268cb860b593f5e986fedb0f10a942c37761e5959ac099d5bd032fa80930f7424c94fa450a765e51d64a5155acb1726006a6332fe73fe88e681a558f800478d4d00bd1cd037baefda5136e9ec5d160ce08ce58b43a4c99353e547c9c18e871c36a0bfa102e6a72aaf6f6bdaeed28ed5e7587f210df9bf6b44d1a6c862fffb1e17315ed391b99d032ee38289d3769b0}
\pessHexLine{78b550073678c4309571e10a788898f23a3a92d43daccd532ef2c254b9f70805abd9f519e81edca6e3eccabc9567f20becaf4cb5b2d4d5a9816875fefa1398f8bc5bc070038d2542c2a518ec9501580df1167f6fc9fa1518db6b416b23347b4bdbb8282b0ab6620cc76db88f9a16eb464dc5aaaab3e7eacb6005ad486d44b12575c063cbc0d83e243c18e0febd0740f33c9d7562bb76cd65d46329225ae6d427}
\pessHexLine{38e7e4d8312838ad994fdc66879b8ed03d35a8af717ca93a7479da2914694a8fed4c733cc55124762ed9996c175e8af9d8b53017b9e9c7b67f9c5e7240206a400b333b311c1c4e40c898e1f083238c3f33643845d2b5681010af6ee5130193ba975f805adbcb6ba79fa00195f5ce7f476db5954251d826cdfde0d0a1eafa735e5449168acabca4d405e5c08b6d253459d501e7e41b5485667f3b5c6a6f5e22d9}
\pessHexLine{bc8d65bfbe4e4d670ff32a9dcefd3b5ed756b55fd35a31088b66d5960d7c79847968aa9ed9c8f0f37b55c16be2f9b994ebf1dc9a3ebf04b8ab49d5e9f95c38df28c57854731117ee86562e8f99c01b5dcaafdc6dc79ae3544d6cd907f8cd95103f3ec059d3c273b7af0b1cbe9d249ef826bb94386e12feb4e6bb64348a0d9bdf75edb6c6df82a435cdb65dcb5a2a9badb746961bb15c453d719748a69b37dad6}
\pessHexLine{757288337094ec00bbc02d6e666098363bee72891334525fba6b185e83a7adfa3a3fc1adf65b2b70d3865b1da66db837e1db6bcbe4f60aa20fe0a754c576ea86dd01f4256bc9bd3b4ba0f9fcba797cb1a26c2e42a81ded4cc6db8d360afc52d146d1ff477bc368e330b6e6ff3eff02504b030414000000080000002100e0b7312c320500003612000021000000757073747265616d2f504553532f5175616e74}
\pessHexLine{756d414947436f73742e6c65616ead58c172dc4410bdeb2b9ae2c06ed855e2b8ca070707ec2524a9020cd804aa5c2ed548ea5d4d31d2889991d79b546e5cf800ceb97080a34fdcf9007f84bf849e91b4abd56ab1d75ec7d6caa399d7ddaf5f2bdd4e655c08f4bcbc08058f80a7b954064e4cec9fb2c8f0c83f7af325463c46ff889b50306d68e5c565aefc115751c14debe437cc248287d569cffbe20c2f73a9}
\pessHexLine{f11caa7d1ae981cc3ceff1f023ef63f831cf5181e66f11425964b186b154601204022898800b547ccc3186909be1051da6c74c7193a44806209269ce052acf3ba5332786653153317ccd43c5d4cc1e724e930d2614b27806b99217a89d89232905b20c52baf06c02720cdc68af095f06a97d384db886d4b1557bdaf0326251423e4e14cb13bacaa949061ecf2251c41618290ab22cb5e6219d77bb21e5dae1a2}
\pessHexLine{9e2346e44c8836a8906784372547ac192f63865f201cbe7e398ff8130d13661004c6130acf6e9585b1464c21683b996d0422158b046adf1b3ef6082d459db308e1bb172727fef705cb4c9112f8880e7b9ecc31731238616ba4502aa026d7f3349a40e636af90b2cb57c8940991190d3b4f9fd82fcfbb205f988dfdddf515ecc3e92cc7f770f68ae9c4ad5e5f9dc39943b7bfbef8d52e58890c61e4b84a280740}
\pessHexLine{b925a5a4b9204144cc5aa3b538864cd2778cfa193047aa5da48ba174690332431f286aa2512a4c21fde525d1e660e3602283c229b0c7f884fcb2045f5ff5a1c7b39cc8740ba4fc8cb4f4daadd0b63eec7b405f3dfbac89e64fa47d0eee6cdfa75b3fc64868dfc9fbe6f73fa1b5f429ecc0fe018433c25311d3244b7bde65fde6c35f6ee7a054cb0092984de8fa1695a48f888237371ffea69345369622860e6f}
\pessHexLine{e8616c09230e84b5a1893a439ffffee378aceeaa45a00a11440813ba7ebab464b7057cace1b367cfcb0ddd94de9f4fcb4e13ea7e44aea1a3930b170bcb7331eb964533c4c32cde528473a44d0324900eaae7926b7a7bacb6e46c0db43d5f4be33ecfe8a568c0a802dda5df74ff67b92dffe7489b04b0dbada639565b4c111391331a38bca01664070301048d9d3db7b55fefff96199f5e5e81c0c07e283e490c}
\pessHexLine{f4ba51fab0d304eaad66a1dfc4767b618d850ded2e4c1fd08fa30a648a13d64ce157851087718ceab830b76471be753589cb389bbe5ef7da795c86bb431a77cb34b6f5d8cae2aa80faf5d975d47620f66177035a474ca9d956887548dba4d601debd468ed5c32ba4fd76ee289060a52636ac866e1b6d336bc4f0e06adc48483b1b57e95694b471fbf3f47f54740701ed9502eaac89db4a74af5f03ac63b6e30d}
\pessHexLine{e6c8dd5b47abed57ed1842d432ee260ac5a9b9c061e42a4c48992ff7a6668a82da7ad7bd82c5a7967aa95975fd35f9b06854df4d291b37bffdf1be95aa321722d1a0e8a7fc9ff1071cbfc1a8ec29299751a15479987e4922ba752b969e69753ee2d9e26c99e55e079a3d37cf7fed63ddfed63e38f0c4ce5019e82e3d5445d0a58a47d09bc2b0b6b32c9186bd750d6e86978666063878ee6c281cd338b5f074c1}
\pessHexLine{66d0fcd7f78d6234537c5e0a2761949a64dc9258a391a1169d62f52768aa58f9c006bebc40d1976d3a542a697a57f6d1349da63c73034d4062aa03f75655e06e6e11425773b42c8476dedccd3d4af711b95ae7c606c25c1ae06c1978e0ea4b17616047977328341586f360351d731f7c2ba2f2ce4ae949f9fab30054a5b606abee6e64c7a0aabf1bd39882fd4a54bd85627d4c7333fb8986aa11a3a1979b9995}
\pessHexLine{bb2bd6c3727aa719d7d62577036c35f20fca318c664ba6759196c32d0bed885d8eef219240b854ddf5bae51c3d303badcae9187fba24e679481377d79f08fe03504b03041400000008000000210026d5b2332b070000c724000027000000757073747265616d2f504553532f5175616e74756d414947566563746f72436f73742e6c65616ed55acb6edb4614ddf32ba63b315198384ebb48ebb4b6eb2606d224}
\pessHexLine{addd0488211063722812e2cbc3a1252508d04551b4db025d67d345bbccaafb7e403ec25fd23b331cbe2991729c878d582235739fe7de7b384a10d9a94f342d4e4f7dcf425e104794a127074747c60f290e591aec1ededf8f12a669df9c90451c256482b2c509b19817859a76f3c66768d76229f691852d97d8684a71ecc2df68ce5ce444149dc35a7809709c8ce1866fc38b150531a65e12857081431b05a9cf}
\pessHexLine{bcd8270b421303ddb8a969210e4812638bd44d7a2ae449c3a29884e888d9c61166e2f518836196b1f7f45b62793669bb076f0e1631354e3d76ea63902284d45d4e0833a3983b09962f1e104cd929c12c415b9fdfe23f9a760e0ee0539fa0976fdfa0bbe878199357e8e4014e5c71f7ed9b093a111af9e5c119bfa169cc251125018f86398dcc348e0945a319ecbff8e54f5d43f03372e06a84bd29bc8039b04f}
\pessHexLine{4717bffec1df1b3f1207f14fd4f541c8e8328ebc90f16562fb09bfff10cf9dd47f0cc2318f3d18a8763b13b902de4320b385dfe3b8bcd69948435c6ec9c56f3f0b955e18a76cccadcbaf7403de1a36b1fcc448bc17045dfcfe17aaddba8e66d2ae9773e9e4abba6f232ba5340b00e8b4e0adb8c385cdb39024727d66b5b080af81f5c290e6a7731ddd955b4bce42d08d6994ef46a02b919e20a7cd172100b578}
\pessHexLine{84aea1d11cddc86cb8bb834e97b0360d39ba5143217c94c4bec7e035240b865c0feddc13b2ed04aa0e45a1bf149794385e48d0a8028e19721024c254bfbac1280e13f4b529f6b8f89c2097dbe0caccc8881853c232273dbdb4708a630896b21ded483f640aaea32d5de77fa547280ac8144bc3e6e8846f1da347981950ab26b6ede2220a89448cda51b889b8871a2334f042ccabc904c14a7db51ca4bbdd3061}
\pessHexLine{9872a7caa93600b8c7f2b64cba4cf9ac40538ee01cbf528ce1a4a1a5eeb6e3b88ee2764009c55266cf7200f0cc73ccf0f06081804a59062ad6497a6abe20349aa034f1c2a9b0a0068fb24319066ea111dfcc379ad08a4cbd62350962b67ce631771f437ff5d892574b26059a759115d11e1f45cc14a67767666d0d2a412b5ac74e3d522a4205c00b90089c5fbcfe3bcb29d71bcc40febe184117afff598d1274}
\pessHexLine{2b6bb4690810a01ca6804a518b273559133d37c1e73614cd1504ab9e69f8448688b7ee9d3c6c7ae16e96e92cd1796ea078649aa19cb234c31c73613559c0d0121f816c984c5eb20c020883eb17e9e1dd669321b207a548978722699b0f93b294f73c30b0651509e6fbeb4364c850e0515453810b1682e6573a16329583e74235e1d5c1b06e2c40b5807763d4980e502d1fff7c109eaf1b109d59ff8015b17214}
\pessHexLine{39971e4002597979b5c375c311c44577cfa056288ab6ccb505b37d60f6590b458ca6047a6ed609f39cbef0e28fa57bb550e2e7de274b897d3741d44d7af63f48438514279c162b1157d3ffa4cac1edaf02983a2deed501c1ad72eb1b731f3fb95ec8c330a4154aa87ff886d8bfc8aeb8694200afa86782e4ee96d906df0dc9ba1ce2bc48e53b8071e9596ab67770265baf6aae6bd191673a8f976ce3b9a421dd}
\pessHexLine{6dbbadf44bb2b45a855bd8b7845253c833555905b3fb98918a2750e6a59523b1342f4345a439638617ea4d5d060fd3ad5274b45516346a3821c52ad959cb6bd730506fa17a07fe95db472985076797ad7195c8bda74f28b10d2e72e898ba53c17c96cc92bc5e89cc4494189cecd75be0e56e68970354ce480baaae71af0a912b73523449a96dbb59167a8ea5157938747a57d231a1ab4a49497a0795a444f52f}
\pessHexLine{a4c7f4f265544bd6fbaaa276b53d8ac863a4e8b797a25ab69758b4f1c4b98a6675b3b3e638023beba79252a152900c2161db7d4998543b988455a26af6e25f8d2acad898f0728cfa92b28d09133779f8b3a371e814fc67de91b8a11d75bb0f8b00b9dd2ca212ff76fa203981c4500b53584b2f8ac825aee7b087c4615ce5a68780790d311c5a04adacb7f585230ed78e945de23153558fb4a0aa881ff1f73f6b}
\pessHexLine{ccaaa45d47a954fefb57be455f7d790fe13886043642259751c75f0fd062ef80180bfbaac79add21dae4e0b5cbafe241042077b06024b47378d40d9eaf3f9293368764feccb399bb0a1e6a4d5f943ccfed530851c77a556d9b63a4a261353e9ac1ea04486e5de3c9af90310028724737520a273647498b77b56f11c874f3f3bbead708643ab4eb6edd6e23b24a5a9d45c9a377a96cd72ed30e39e04c72069f2e}
\pessHexLine{c5837ee51b92895e73fa08faf73b62f14ade50d76fdfe9741da4f5219045ec1a0159c9d7e546bd22a29de3d5002208de5a6a1e9d13289d68de87e2ad606a32ba95a66379619deb6549001e9d69ddf3f2a9a3840b19b0b75f5ebe5849d3ea8a06b3b46674fad0b4ef52df8704137858a07459256beb58da98fb7e69aa96dbbdfa714b45a7f9ac5589dcd062e1499134a99da355847753b466f0733bf8f7ab2536}
\pessHexLine{c6af3876b2b3710342587ef8fcc967effc1400646e1296ee630010586923cdaf508b9e5a4b6fcf9eca2753f7ff01fa1f504b030414000000080000002100c6af7c8e1c1500000c5b000027000000757073747265616d2f504553532f5175616e74756d416d706c696669636174696f6e2e6c65616ee55c5b8f23c7757ee7afa8200f267748ee8ce2a75d8d9095b002048c2545ab0002160cb7d92c0e7ba7d9cd}
\pessHexLine{edcb5c9c18108460a1e4297690470381e1ff603de707c8ff617e49cea5ee5dcdcbeec87210c89686dd753975ea5cbe73ea546fca659bcbc160db2ef22c15d9665b568df855d2acf36c317d5624f95d9dd5d3175b996649fe695ba44d5616f5f4eb2abb2c8b72239b2a4ba71f277596bee7189f15d7b2aa65cf2834c3f49372b3cde5edeef9f24bb9a892e9c7d9e5175b59254d59d5d3afb2e272fa6956d4b2e9}
\pessHexLine{e9f6750254a583c1dfbf94b7dbb29633a1dad592c81d0c1e4ffe66f0b7e2f9ad4cdb462ec52a2bb2464eaee17559890408cb9a7629f9af559626dcebebb514dbaabcac928dc80ad1acb31abae6d02e6dda24cfef449237b22a9246d62281a672897da1d33aa9a558e5d95624c572d0c038955ce54c8d481665db88860697db047a89ba6cab540a26682ac4674d2dea068782298bb2114b0934cbe56071471d97}
\pessHexLine{b2ceb05f9ac372613d65b5815e48aff3642c3e2eab42d46d9acabac6952c9245064bbd1b0f802c9cbd96d5352d56942b1a382d8b65860f925c6c92ea0a86ca931b014462ff6b1cb92a37d0346944d5165364129008ff93b7c015cdd965b69145cdc3d4729314b03f3550f87c05dccd64d1e016e6121a357a7ae292e203f385de8c45d16e2408198c946c8186db6ca35ee01a2e9147695903bf80c641cdfda428}
\pessHexLine{61ff2f139655213e2f6131b0835f3e7ff102c92e40a4260dd0886b2e2bb9c10524357003a4633a983c1e0c8a6423eb6d02c460a7e93fb4b08676f3cc1790722b81bf29fc67295c991d0cae932a4b16202afffc8d7822bebedbca47bf112f418a1bf8537c331b0c92c5a292d7e205edf2d0b41a8927e7e21b71fff677e2fe5fbf033aca2205cd691b1a0dc440c02e5479b215c36b7103bd78806fa01f7680de03}
\pessHexLine{21eebfffadb81da30455d8ec76241e41dbdbd8681b5836b60906fa3d92a186d19a5b804cbd78c303c6874279f9150d887fc340bc908fcb321ff54c62a9cd7804718b9b524467153207bd3a457d9e90b4b3222a7d2bab24055240f44994eb760b9b853b03d3cba4b0fa3915b0c34831f5fb14d5f41082d59f4cf4aa2d80d2f38f42b227402793798d0c4742bf0a553f11b8a824cf7e2d978e0d6834695dd6b25e}
\pessHexLine{a881c4509b8b43e8fb00f65e8b8ce9f748ff792b269650e4a8d436d2b385409cdc8ec54dd6ac89b79ad55955377d24430f43a943e7d19cf6d7ae061cdaada3f1ae471da1003bc4260495bb8255557576ad17c896a5c4bd685c57266af4747ad93d4b030b72e8ca50ccff8b7eab66b0a07f11a7b8313c00fdbe1227e28c9e21d3d4c834da10e7721f5cc142cb4dd6b8c6049cd3401b32c39779739321a3f6b31b}
\pessHexLine{481022e06797bfe21ce5ed5c2cee58bae46d037203db03965c940538c397a6cf0c9fa353151f3efd885a0c22046e0eb414441f378e51456f2c696db12af3253f35cde139380fa09171c4b46e377370759795a85639bc0456562528c3fa7607e54a8be6b5cc571d91d52a760dff9ce3aa9828b4c9a39036dd161bc1d36d5bafe7695237c75109b425e2e5a6cda1cd6633136d0d5ecd984d7e5ebcd6e63a5c44b2}
\pessHexLine{5cce41f0d7604d5a117a12e2b8a6b2c5214ec40df2da3ec347f6d78d592289c34bf5662c900c986aec2e09a75e6635a8db6216e12e76712873152c350c0d294cc5fdb77f6079481d83d73a82e108aa21efcb6c4af311dbc161e2dff2cd1cfe83225cdd909621ddf802689f1db545156c489cf3b95ced673cbc3fc125dd788cbf71187fddcf789c05883e96f196b003f8aeb8de8e48e6096d3c0cf319bafcb4db}
\pessHexLine{50b78b631460d25580c9a10a005379fb8053efd807787ba87c4c62f23139443e7096503ef6d075b7d97444e38902990e5f5c365dc383b8f1f36582b61b48b01baffec27f39b478580084a5070a119ba2b8818c730c128d4894d5af094b2eca5288e0004b5ccaa285600ce806000f716f86b8a02c0818ddac4bc2451805a9088ea2084212f155283f1d5bc8708d40119e903b512dcec5d9ce250ee30bf71df83a}
\pessHexLine{0128b4ae1dc7a5dad949b82d699febf9c682889a3d25103b87e8cc0c575e77c7db414d07956ae258e5c3bd1e7755771cf11a405f3de34150ef3dac92ae93e252c620712f992e52a6518707016ae6f6adb25ec0999931448140a9285cd61cadd34e630883a275a732020c555fb735a70db282c24b88a2b77952ec922d464def225a6ecfd8e605a8eb27912767b45e4a0e90af6b4fb45cabb353c2d006c7648e46}
\pessHexLine{115db7d9278c1d9b56ae3e4fdcd660573d81ed72c8fd35134923d6d08c122ef34db924ec088f48b29eb9b1e565592e1f2f9225435a08b18b346f970813334c98a8e0d9a4ad30622eaba626810237d042834a8a1784876340fd662d2b8c60701e2b5cf000e7747f630316462570d4038482db7aafb02fbfa15e8a284420df7f8b7902156d9f8b558261365243a3e1a353355e7f275815f7c169b88b93eba1a5ba}
\pessHexLine{d99bcea27f0312874b239ee0db682a842cff3360da8f3f70a6a313d50ebf92493e05c82e5493ef94079ad2624e5483b4ac3b0d8072eb118947cc6ea3793c0435c405f67be00e8602f8f56b59952182020103fbb4a61d223e6222802257de83f38f14bce0a90dfba1fb8c9a11d79d56ee1e5123b31e7ca3c4c9ae874478aa64e6ffd67aa87f67416a83b416981575555f51809a81531b1be9312cdc7fe69752a4}
\pessHexLine{9d836be58b8f6d63f5984047f306f55437fdf10730c2ca580e2711793f46e06399878377d1d038d68a0976d9b076cfe6f676eedf73cd643c00d8ca25338f58f7e7b73ef7ac7bf3d836ece7ea9fdf8e1cb67a3c7b24cc2f9867225c8e3fb2bf1c1afcec0481ae6967cf671da8ce4c08e3d97137b7301e1ce129d576e0bf347be1ff3c847a87bfd52bfc1d50a6531fe464c10adbcc352642c0ed220b38222b0bc9}
\pessHexLine{7fa075e029f02f4e5520f9f4dcf4e7ae1cc705cf748c6aa0dd17051ef6805f3599547bf4335179534af3556543074778a443218073000230350f701d74f1b4301425956ff5e428223c18a89bdf4318e484e030b60eccaa938b5410c9c84854c067bb45289e3234d2f4653645beab5cc0eebc8c059b48fabbe900207ba5446e93134f4dceedaf38a778c1ba114b8ff9d5dc940cfa3445fa0983bd22cf0a8019cd}
\pessHexLine{5abca4ccc5b3ea520c316bdfa8b311b0404d48b3b1a2f3fa0da9190e5bbf41a22c63d287648cea3ef1ba9fdb5f7b1983141ec5188582d526a738a6cfa0ca326858195fb2ae2d030eef94baf95742d630230e70ffef7f8057b047128c09a0bb05ec16c56b43e5b0e8500d5b9fe0234293f4244dd90e7c620f620112569973762a63c7119eb6576d1173b9c32b3e50d03acf07115d95bff2b57c0831ab1ae1119f}
\pessHexLine{358c82fdca8a65cbe1e895f5a26803ad1f84b9d83de2793234cbd6f04e490a6e36bc8700833ca36bab66aa0967e7ced42f37e56df6dcacde1e24f6e30ee7b0310a3c3c01ff2710503f52dd28d4e00e61f01887c4fccb4ab43958707a51fe7e4f2e32c09efdb8e560fc198214c242797a105f14c345873f8ffaf8613910e1812300dd14ed01ace93067177b3a0c324f1537cce23c1f73fff63f21c46d53f95923}
\pessHexLine{1d10b7cbe338038920311de23e074758e4e0f5f74fb27998e099c626dbf2068d21336fde27c59c53da78c181c1356eb69497aab2406e28aab23b81ca9c054ae2e55f7c80dadff53dc1e283c0c53ec068f9be1b23aa41ba4831821279af0c2439ccefecf0e3210b03bc497307cf406a3acf5012d89fd1801147466fc298704f76a9afa048970fd5c9c6292150b5531dcfe6168af43bb78e25ebf576d6ac59bcd6}
\pessHexLine{eff35c67c078d5f1b6282d5df733e3d53fa794ac2a8b2adb66db026392daaedcad9ea2b2a95523752657716dd5e6543815e7893e7e69196ac49833bcc57c148bc9707d6bcd24e7b6f48b6dc4c1ede2e0fdbffdb738d5ac0f6b6ffa7106609ec7c6d8bdcb8e8553597475ec1e91e46e15707b9f1043879c81a1bf8d5afa98758ff05059969939b8571513cadef3e13d6f1d4eb2ccae41ef8a54b205bcffee5b31}
\pessHexLine{ece514c0d8ed683090c552e72f834a9834073e5105dd26bbc594ee1391ae4b80a722018f9e1144b5d53269d9168d58c8bcbc11af2e5ef5d5c024c5b2dc6096f985320787d6fa5c1835b7256043ac017b2deebfff5e43858a4e6a2ec671a1722b625e03031e8b0bc7ed81ad0363da26959c37329758a007dc85bf619db1d0f9976e0434d4b18c9f3241aba165f68368fb93e0198559fae5a48bbb74a36ef4e408}
\pessHexLine{aff513987b88449a41f8747454a9c95776a3c72f415838d3e70b209b1996764e569594c261b0c896b268b0bc545c2779b644c357a0562ee5a52c24d5655262a3f6ad9f91a4b9b291881f3de377e17b869efdd249b17e59ea710faf03f730f276fa223a9b13410f7fa95ac523aa8b78446563a98b4e2ce5c065a29d18e314d3646b0daf35503bdf2df5c04b7fc917ce92bda1a8f240e50f7a7b18c106a76317af}
\pessHexLine{c1a9b6647a48aeb2d83be6893fe6d079d91d99103083431edf00975878a9958245f81fd9e4e1f93d891e441c98c50a2b1e5116e5b2a6ddc3aacdaba2bc4129df99a68b0833d85159cd1760559751a1560e1b7f9e8a0fc5059ecd36ea479f9aae81646872066efb8f7aa4df8fa27aad746678a61b3d06f642b707d416b0be41e47081507778aa3b7da81b7460e58539b519e692dc5eb65aa1bb832146d30f6c1e}
\pessHexLine{082c025664c46d0570f5c236058a9fd8c8091c2882614f4b5d433988ed1da20d77df0e3a072476c6acd65f7e73a3eeb98bc32ec29c6fa79bf246730bc2ac3f9ee930619fd4e3f6c0860a5839aecde2136a24b89129d76e4a52b124bf2c717fa8365f16657bb9c65706b8c040d3c117e8243d85e40b2b026f1660f1bf78f5e30faf9ef2d5062c4fc2d482571cfe6a0bd2f68a6afe1dfc305f962d209d3998de72}
\pessHexLine{e5af89b6183b29966bbccd4f705ff14fdce79a7ee36e38513cbe48fd179c62d503f1244f788aa033a99b6a070ba076618600bb9ca11c68e1e0066f00c40eff0ec486a9f3061e86008415a9e9d2efb7f4b3df1a853c15dbb28628e81a908055ca37741a1fa585a095d0bf19101ab2e7dc1a26b3a38e9c616150d3334eaa1bef8938c94e089f2d3de31186e74e4b886ea92d7a65c0c78504a405cdf59fee9e63c2}
\pessHexLine{a45da857d3cdb612bc7da3773b09508280c40698cff0d79061d8acf0db2780e42b0948ac2dd0a115131dcda37a680dd05728bc4a7aef24ab17c2a189c0a18eb2988e3a796633542a25fa3fb7621d64a67d217f384bad30555936565071c3413da61f048aa27867a8b0aa0d984981c65da64e6f0d6f04f01d38acf8c86cb20e5f3b3847d5167798ec6daa44e1326af9049a981a0e516ee465c24aa08a0fc44bbc}
\pessHexLine{66c7682e758a3a7638e7da389861dee022d4bf359b68b523e3ac70d8295055d41c6bc3da29d1b7523ac3c5b7cca2e1e7493345a4a2f5e962348a9e5368753bf036030b6918dada32b54ed69cc78fde5480fffecf9fd4da82a483a26ace4da89c55d3de162ae374d42d8c61fcae96457a74f3297675cbc654aa7270b263f9ee1d0eefac01adf7fddbffe82d5a3ea62c9ccf19d432ec6d0f8d4d9c323a650655e2}
\pessHexLine{0fecfe6b368258b2a891c752628284348fab8435c2e8c99f60eee6cba46a0ebf4874d0f5335385fa587b20b2439da31d6a662a40c26b75ddb56b717156dfb3b045f253aceb9469ec59de59449afc25fa055948a05f1bbb9b4a27a78a46ae7f2a1ed3ecad93a68a9daf285014aacbe1fb66552ad62c403d3d474e341b1ddac97cc5686bbd9de654cee19c2aee5a57cff48ff7d3e5abba1e5f1f0472b5f6b0e71a}
\pessHexLine{6aafe49b54dbd11a30720f488787dd4bd5f39a317ad71d4ff040ccfbb39c95f69f90068202048e5956edb124493246eb7c17ae20ec70d97022daa94c7c4745eb2b4d8f1f6ba8161f86c5ebda12bdb716ee372f466cfa9bbeb33622a4d3087f14d1caf832f789f11e976da4da3ddf117b58d1a3d68ac09f57fc95a4a3944de9051ef6a02a8cc551d21fa9bd705442c5c41eb8b2171c18a359b57137d63a5fbf68}
\pessHexLine{1fa104f081abf17509515268bfec786ade869d17c85525ff03a9e2e96e77a89de6d93e957542c2e046c1b988b91c7dbfe05c4444dfbf6c701eb87bf7dc0816e0dd3e38f70d96d794b8004be95c4aa02db772f954d5ede85961ef6f67e19d849e3e6a76eed2bb85cf30e57ccced7375c2468625a9524a8decf78b23ef386d7efcdc07ec3e05d47e962a3317eb79aec0741fe2cfbd08ca1e98d1ca390eda952ee9}
\pessHexLine{1976e60659967d2ab73c82c01b85c3b08cd245efb05d03afecf2404e1c6292ed7d3a1acd393b64c68c83745b37b2f5b9618c153ff9456d4a1cd968e1a759e870042b1db5f562f651c236695c73e5df5d236b600bfffeca8c153774cd69cc509ca23c8ca6c122a23b19a083789934cd34b5f50f76faa3cb1a026df62de2d914852310dfb1b0e64c19295b6cacaeb61c01b5a9d2c4010bc19190a35d002bf1c4f4}
\pessHexLine{179c31dd9edafc155f783912a3bde3c4ae9b5642b463b2515f66e16000122b32d16567331c8e885f6532079f429e63cdb56dc8155da9849f772ac1c7a8546e86d55ad906d382f289c60e4cf158ffb435c94e9a773c506fa9f2cbfd8414eb38a58d1709563ad3fad4356873bca2b3cbce49cf14bfab55a92f5b2198cd6535311d1296b8e08aeb58e8ef74ad325b7bc55fcc19f41cbfd2ea2817fd3036249aa4ee}
\pessHexLine{3ffde9a49b775b1e9d75dee52bff12c967d71e8449e73d46145b132738bb4a0958e2821d60b77955d0c89ccc0a914bd8654a541f62705507ae17e83172def51137c57f20ba38d0887a97313a4712e14df77579c324f40d4aa81f02a18e6d9e594b263a6866ee9f9385071ae78745aa7883d94307c06d951fb2d5279113a0da1c1f5ca80384a12e5daebd4342750d43a8f7093678331b853fd5718061987b4a62}
\pessHexLine{fd28712a06247aa5c62f79d595aecfe987f934608d8dc0549924b0caf4d6fc6140e9dbd41db73a546068bf39f85706703a85a6d12253e7fe89f7712a6ce1df4ddc518cdb0b8adc8cc381b8c2de6674bec4a0e5f8682ba2ced85a2a24f16a4f7740b9abb8701e80fd50669def791c25b7409bfec884baa1b3033606c8b103eb30f66498e8439283216604bccc822f5cd99b92cf72e768d975e9f8b936fa5ea3cd}
\pessHexLine{6e44f4e801938a0fae3bfa24a0fbf5362f01f9ff4730c7766275df9c44e073b5c15c7207a8b814eb325ff21750a85a12fe9bcaaa4169c08fea64686319aa444562ee24c41e463a8eddd39d57e9948bc1c9f6dea5e34f2e46bee732877f688871f0313d2e0c8d1d4fe319f7715fdb0b8f6619c17adf7ce9e46b732c54ddec38a4e654eeded3ea089c7fa1eb125431df836c6dbc404fb9b63dc89801f97b543dee}
\pessHexLine{a8b8530591982886f5c60b22b998dd13ce3d75f257a380688d7886114101191b29182ff9024847bdbafa7f35f230614732a800e83ca8331d71add31526d13f52eba281f89e047fd570cdd71bfa3fc5fbbf504b0304140000000800000021003eb9a5d5170a00007723000026000000757073747265616d2f504553532f5175616e74756d416e676c65436972637569742e6c65616ecd5acd8edcc611bef329ca}
\pessHexLine{0860cc489cd1cf2958798d48b214195064d93290048309c1217bc84e48f62c7f666695f8121846ae4910e464f89a3c417c4eee7e887d92545577934d0e6776d75280e8b2eceeeaeafafdaaba47b98a9b4c78dea659653202996f5459c3eb676fdecc3f6fc2a26ef2574d2e4a19bd54612cca01dd2fc23acde46afe495887f357613d7f22eb9dac90dfcf1662bf51955882d95189a896aaf0bc7bb30fbc9fc04b}
\pessHexLine{598b32cca092459289d945b3923584450c4f5f7df625ec541957b05625ac64119697b3481575a9b24cc450aa3a244e95e77d990adc83fba11489ac9023c80a4258cbbd88673b19d7a96100b2a84522ca393cdb0a1c6ec352862bda68b879b811254609f0082456804756355a60a64fe809dacad0899c84b5a86097a2ce9e91560b93194d699f5a439d86752bee1c3a15701dc94b01854011e1a241ab8bd8abd3}
\pessHexLine{5235498a44d014d54644728dd3b029452c233c1354194699987bb37b9e5784b9a83661247a1e7c4cfc9fca326a64ed796a230aa822fc13c313997cb641e96a55567ac16ec937191e14b19676f275293661d99bfac218e2d95e448dbbd08f1a97f58b300ef3b08c3d2f5cad4ab1855fa2b361b28333b8fafa6f53383b87e7b280c943f80deca6142f33e334f648d94428ad36ad2aac43126d099cab77cacc915b}
\pessHexLine{e6806691458c9be456c0cf89ac3dca03f843eb4a98847b647a064f94caa63862a710e1b79a30b572d3202a540d13ebe7339698842d5411a97cd3d41c5cb158b7db2845e0f7e6e8af60b2c5af3735cbc306d8c17ffeaecf9e1e5d41dbe0e9eba680fd0ace3f06b9c68ff9438c29346f5a45219e7987584f70fa810feb30abc41466d0cea0f9c494f40110b87662d3dd834d1ea9438a0f5591ad01de8f5aedc15a}
\pessHexLine{bf07f36d98cd31bb6a44179034d21a7fc0cab31ef4356afe70b3c92ed9ed9dc0673a0e7670f5cd5f8e89747c89fd3f6fc386a3e687ef496e07a47876422a05b4f2c3f7669b8d069a742343af7254496665cd2cc794129c6d7d955e22a0c0442b367d07cd164b1f1d405ee061026767905466ce1e9ca0729d6513d8a2edd125aa14b9a509705d20383a71b2afe0b21a8a7a5dcce85835e7128bbb7791cb94e469}
\pessHexLine{a791ebc47e23c596416475895b4deaa39f703e110521b17c8b508efb77b24e59c74266a45cb9ce746e13ae27a4a34cb5d26154d3f781ca044d2f668433b317541233918b8250dc0d854d1a628036543f34abec12c3b71402315ce69271898b076315b997773c55b13892644367a3b28b36b27c1b467e176dcbb120e253fed7a97c3c833ffcd0c1aed996e83993e9ab0ba6d61481f16ff5a3a4ed0751675fa9e3}
\pessHexLine{a83385c4b18d1dd442ec6b1207a08c90a22221296ae0eabb7fec7d585d7df74f5cd34b2bf8e8d1c7e63bdda330fb11a5918445a93058b07a61242c5a617c2ba0df8196df0309bf8505bf131949f63e33055677cef81d888b8060dbd773b82de07967ec2ceb2dd8ca98312df1f03abe48d3e34b63bd7cf5cd5fb1436922f1692d96c826ccb22051480a25264250ac1f41b98385ae3f4175d160e7b37cc48ba6e4}
\pessHexLine{cb24ad8729d22519d57e18e90a39890e83bda31ce655bfeabb1185a0aecbff48c2a1468b410d20fa7bf070ba248472428c8607b4b323c45de4f7250e3251241878b7159c1d381968cf3b2515a5b9617b0e3fa5b0270464e33f55c56f9b440bbc22b81206c6d699dc60f78aed18c7bcc2bd8e6606c37ac91bf0ba08f4fe81d49da49cbf575fff91b216ff58d13351c3dbde0ac939d9527730db52cdb754252bc0}
\pessHexLine{67b535f9ad56bf64ea12a9a14f426e983a19afb397972899390de175a9e23901c148f26a66feb01bfe4450f8a94a72446aa25fdd88ead7a752cecd291fbe10082f91aa824224668435468f9e2aca93fd5cad699ee696ac914eaf23213686b03708326de35bc0efd168242c36ea8fb6527b5b518e35842813d790fbae531d77f54ff607adca38001f56a0e5ad6bc3b17a8004fffe17423cc25bda856f10c6f100}
\pessHexLine{265a70d17dba6dd27dd023a7abd7cc2865cc5e6ce4cdc739dcd746d16140d40cc16f7d7bf05b51aa25e0fd34e55553d8f81be524438607961c96a2f18a722a928dcba12f856e98f09ca47c5c263a0bd79515edff429c0adbdb74e8c311d01bfab207413770aceb59ba92ce3a5ee7d6b9638e15be13513e54a9dac16150e087d9f97e5cdf360fd79afa3d3bf95d0fd6eed405f03154e2a2114524e8cdc679c271}
\pessHexLine{5fa2062f44fc6875a4ffa0b5939d876d31185e75a9fb56dfd57aad87b9a211102e963c9860a34fd889d7b412b1a57f0fed032cf51aad203c4b3bbc23e2f2ab912bef2a53d1efaa7149317e09e334f44f7565d06d92d936cfc38d46f1d5288a9b4b82c6f1f65a7f7f3a9d574dde952c2bfeb5fdd069614d5fd43786ded2eb89ee98493b7778ad34e79cbc4bae6065ef925c8c16f65c7fbccbf391187b61958b24}
\pessHexLine{1c51fdfa3a7d52f95bd7eb512bf1bde9a04a7771d3911db5d935d7717ded76ba0546627dd016c3e232cfc74cdcc25f67e461993fd2f790d9dd4542cda567ba91a48407fc6d2bffb0156c55f7d9ea14ef0189668618c53cd40cbb6bce13fd3c6ddb40cc809da09b0fe566fbde0982df3fcd1b36fee58ebc7b44767a6efddc1de071f4ce59d847d5494a9f057c04fa59d566c0d59ffe0c6d57c70f6ec55863459b}
\pessHexLine{f4d0f657e7c4fbc0b3bbbe538bcea9ec3be31dae64244dd791689cd7a89c169d6d17752a2b0d745513457840e7645d1063b9655e54cc8c76b61862106cd42ea08dbab41536a96c8ca0daec99a6905b4d37742b51a0de1c7b5876909dfeb2f3b4c907fae9c398cdccb4073ba252468e587cc2c24f4fdbfd0e3cec6cdfb6283f969be574c7760e86a3b1492574c0e64db6342bfa2ee4ace99cd03847ff24a50dca}
\pessHexLine{924adbc2730b312e0edd45c8c85dafc2d90701fbb36f4feebf866e894524e3b6bae35f43b1c1521dc8b506e4ae8de8bcdef66a39294ee7e42a0eb21a23688231a3f9a241ef53304d8d2a06890feb645354322944fc44231a66dca6fd1963b4a07349644050ebe7852e88adff08f5a89c4f1eda5bb1f5d7bddedc663a3d250c63b52bca78a7d17bcce863fc64a017f2721e78dd736c1d3e719c069a9e70444c44}
\pessHexLine{835abb6b639142c2dde10f0bffd25eec167d5197876206ba3beb49d8eb5558c0ae728d294f574fdcc5be306e18b864ecbae994843e4fa74450183825420f9f3705e3e99c3c1c70ea91c2dd0d6024ef8f5e8a0fa3a9c370a3518b005c7303ca08ccdeda2d263b43bb9fcbea65cd37db2ce23d0199e6bdc873cca423c88428f1aec874e47db6c325522c706a492a964792a0edc88ea7c16d1aaef15cb9d1ebc8c9}
\pessHexLine{1875bbb11319e6be73749d8fd3f7e8ce6c905f24e7de5c9e0abc34add11df6c777bc47a9984b3b5ecf32b493dea97ff8d658ad9a1a429e776f58e6b7edf13bd510edcc993707bdc357d989c363c47efc5a3bea9d2e308e60e349e134440ed89a1da33879171ef40167e17a7204a07549c58616b323cf97a3e2f6a3f894c0b709e6135add2ca2fb213d331cae0d6ed720c30bc068f22efbe03df61678783718cd}
\pessHexLine{0fddddd38f9f47ff17c67f01504b030414000000080000002100cf3efde15d0700005d15000027000000757073747265616d2f504553532f5175616e74756d416e676c65456e636f64696e672e6c65616ead584d6fe4c611bdf357546004e67847dc956007b177656477bd3002181bc70a90c3423be8217b868d70d834d99446820e81e143ecf81a040860f8b24092a38300b9dbf7fc08fd92bcaae6d7702869}
\pessHexLine{3730046866c8eaea57af5e5715b9b1499de92028ea656662329bc2968e3e7d767212fdb656b9ab378ff375a69f9a32ae8d9b327b5e6f7469e213674bb586a75fbdd0dbc256fa941ae34ac7ced83c08ee1ffc2c788b9ed83a4f74424b93abf282741edbc4e4eb8aec8a5caa49c5ae5619c57653d40e769955892e49318c2a087e0793dc6f092bb94aa6c217d25b1dd74e2d71a132eb1c4b4deef41a6b13736664}
\pessHexLine{cb0b3a7a5944f4985666ab93a0b8f7dec1d238ecbcaab4a35217a5ae74ee14e3a554e509b6a4a575a978ac22e2dd1999c9e06ead9ca6735b260170977a654b40d33a011aca4cae55c948970080d08ad26c8c33675a9631e004668203ff730357124c50eab5a99c2ee7746eb0716eb1a15ead4c6c80ec20d185067d39d0da0667e7390a0eee0741ae36ba2a54acf7b3f8ace13a082cbc5015e323a12766fd9b42}
\pessHexLine{970a09acfc8d76cda6c80c36f6db34173f6bb67d266c4fdcf8483341b63292f4a1bf46299ff8844ec88b3e130f2a7b0a0f99de52b3426caaf6d7d3cc14854491e815484ac05258d00774fde55f66fe833e38a682eed17bdea6c9ef84d111bde4cbf7e8dd99371569311503ebb0946f7ff3eb5ef1baeb6fbe2ee91d0a8fda3b2fa9b8fee6cfacf10311c986cf95a58dfa0380b3ac8bd2ae4bb521079a32d267a0}
\pessHexLine{05dc29586410ce0679d05b641dc143b6507e444826239203a26f80f37ba88f42cf41810bc701d1f577ff08fb300a2a115ec340318b9c7dae1cfd5c226fd6cd099722205e648e1614e298f8fc9d197731bbfeee9f010b1ceade407472781777d0041444e1289b912c16406cf7ed8c8e6904b4b97ebf25f65b2196095f5ec06785ba03d6b20b7a31e97bdea76fce5a8a6255b9054effe0176ac2537cce056277b5}
\pessHexLine{b0e7031bbb0221a73e998f65d76c5874961247ac4b87d3d11608ce717b7471a09d1c70bd4535a344fb6327296d99f4695d788b2912c394bf5eddc9e2155d7ff58a7ed9b11e368281c52c3a03dc86c8834e0437f2def29c2a94a99431850fda7b8f44314d2e06fae8cc73413be5b741d89f97515a89ca737ab127ad39a965e5b3c75fec0a59aa00eb9420e0b494850d7d305a647a6156abeb2ffe08935904a188}
\pessHexLine{89c76639942efc4e7d87bfb805d3406c7ea53f26bd5c9eefc8650e4ece172a494e65758e33cda1f8f0b85a753c19266a87a72bb0bb0befd56c80c4af4b6fe1f7d17e743e4f4c6c6a4f1f529e71bb4543e9695bf089e700e0bb43b7e4854c77e684c3dcf4c06d9eeb35fc3f907c8e4bcc740064377aad3a1f75814ec3c9b86b755ba81e0d0bd51e271ad6c3fb5cd0dfe975ee11d4f9ca664963e3ef3d1462aad4}
\pessHexLine{9efb36c127c27701fc3bec60fb9c56751c83c13610afd6549f0e705c7248af1d53c3cf31dd54a519f8af73e7cd59f80df54d0a64e35d5e3d80a9937fe746fb72f76efaaea03f670ce80d3e7df3dbb09df690debe11d32da57f8c6d4faa97419380cbb7792f395ae3a22a051785f9272dab77d7d5fdc6754cb76cd350cfc1ec3403be9982e5bd82d874a427dc6ebca91f8a316c6206e661a2c23491c9d85b02e1}
\pessHexLine{431e1e0b9ba9f2a04855c56371beae332e0310781cd765b5db92846af1b9901e0706b708e7b90cb14c1dffe2ca76f279ad30ec6e85a37711f6fb2d4f572ac35e1462fb1a060d8d873039a2eb3ffd9dae96da4ddcdeed3c5283cad8010a26dd85cc4355bf88c29db93092eb1e3120a5db59e748f59e16981aab3835ee12b96c3d450802399341d7d589e6d1941b35d85098c9f3f560d37b74c61d3f6e73b9e121}
\pessHexLine{bcbb3d9bd1835111bd655bb3e16d0f5fcfe770ead12a8b1ac797bab473aaeaa57cf34d51616fac886d5eb9b28ea119fcfae13f8d5a5215b952e5e8a1d1a1bfde9446ce4957d9b8f8e320fba6bba9b3897ed6f6129cc265e7f2e8b43f87c905788c4752ea0fe31b8b2a14557d245e713eb6a3c14284157214379ab402b34b87ccf28c9ca2bca74b4cb77c6f42faaca42ea3fffd3717332fe3c1f9eec4cb7d024b}
\pessHexLine{6dae7900e109ba256cb6fbabf7f8bd88a48f6ba1cb526ae1eec6ff12e85d68d3564eb56d9bf58061f506c29aeb03890d54eb966327938cfacb63170391ee4a12a6f0bc2b4a7af4f0c3c144228f3902cc3fce4c0b65e26187ba92ece37a5ce0296bcb5867e29381feff2e79f5d063a7ee0eea54a379536da3b1f4a1f33eafdf5bf672cc4f7fa31638410dc6e589e3e915354365e8e26ce9fb89c2ecb2f166518e}
\pessHexLine{45381de42859b7c778d43fa7fb1730dd9b1caa2bf8131dfb87761d9b8a5f72f0d39c3ce2b56f5dd4d6f8ee89b9c7bfab92374f226579a5317a68677bfc78626dc6c2fb040f8a147eccfb76f26b9edffdcb2bbfbe5366d14f9333d97b20c7763b9cd97cbdf33264b4abcf440faf104fb3a85977ec9fd16422f68330ce438fa675bff07f5300fc2bb85da5ec4008cff0f5c449d8a3b3f7e35fbd4d8b73e2fd50d4}
\pessHexLine{f89f8881cee8589649a171a5cdf80d9dec1daeea1c893ffe1022dcbea6eed8df28197d708b9e020d59dcfc9aed7f504b0304140000000800000021006d375c4a6c070000df14000028000000757073747265616d2f504553532f5175616e74756d416e676c65576f726b73706163652e6c65616eb558cb8edcc615ddf32b6ee04dd3eee658636f3cca189626e36000417224015620488d6ab2d85d31c9a28ac5}
\pessHexLine{7ec43060c086916c13045905de64917c41f6f19fcc97f8dc2a3ebb7b6664405e91acc7e5b9af736f55ae933a934150d68b4cc5a4f2521b4b5f5c3e7b16fda11685adf307c532939745ac13552c83e0b397725bea4abea2664b2563ab74110427b3df04efd1e556c496629d97b595b399d156f0b32e9a21accf2157c515a5da905d492aea5c1a158b8c322d126982e03946dd4e08a6854e76a42a1294292b0d96}
\pessHexLine{a56a2b13aa14239bbda917ca9e5c3c7ef29c36da2411f1e65415581ba8c2caa534247825a500e12442588326212cd1101d67521464e45255d66d48a8839c440e90ff72988061212a8829a5c9eb16a7ccf48665b34ead962c5f9a54c412c3c29208625dc446c21046aea5a9d402c8845176954b5e5f1abd3422a7bcae2cbb2393b92cec7dec86e4dc798b122d2b2ab40d4455a96501f8a9919260ce5267bb42e7}
\pessHexLine{0a00630d01d0cdfd7680330a66274150885c5625c33af0f597da7ce5a6824097b2a02ac623a1876af9046284d5a6f213ed26805429fce7acd00c7e616429cc68e869e3d0cbad8cebe1c463efff47def923d18ce74299b856968ec5233d6dfc71a1d9545b6a645d64aa2c5dbcae615bc136fefa8acee8f9ae94ef7f432f3f875bf04a57af386e67f4e2c9530220f65c1b640b5d1709f45ea842981db5a1d48648}
\pessHexLine{443063225317742f60faaf37907ffdfd3fbea1c9967678871d13da84dd1b9d9d0744d73ffe671bad21fff5ebd7b4e3b7293d1636da6a33cfecdc6ef4bc44186d23553db258c08feb1fff1b04c0a68dccdbffcd6351c432bbedb72db249fb820521d69ce3e5ec9c163bc0116599ed08e688e4d6e2bb42c8c112187bd9eceae121da74dc7f56324bfbaf3f4ba35f1da2e4e17926533b047a1ce6870edaee1741e3}
\pessHexLine{5998d0fdc663713f04a0c6b19e8e7cb28e99c7a733c79068e8629886bab69805100e8dced70d213c74e2060aa578bba2eb1ffed6a935316ee8a77fd2a4f13e5e1f6a9d85e14d133e3e2626ba37ed6c62a2d3e81ecbc76838759fa7616fe5219eb92ad63a83466b793bb433fc85e8f3860ca3ab7edb64a45f1a76ae40f01b4d066f261615c8c7d006a6e26056003ba50587e8c8454351d3bda0856f06d6bc7c53}
\pessHexLine{abf51d906fb0d8f55fbfbb6166b392460291d55094f518abe6745adf34c5f1cae6dc9f1c9a98d719b55cbdc5c2a1b2cfb81cde113a10477edde47804b53ebc75116342c583abce3fa5f5be6fc91c869113c7d05196de19c691de6907a3fd5e87c8f9751768008c647791269b46a2589a0766b9afc1c8c2372b9383b3de95264ed651fc6ea657a22e529d257e74b8bc536a328afc348caa3a9ff31800b61e6b0a}
\pessHexLine{5a5468933f7bc3304d187a4e7b003e8bbf5a1a2e507dcb928b1d3e72a1d00f18b444066c864444f3e0ba9f04c50d3b962b309bab734b56c0774c60b74237dd8eab951cb0d29569f925f2fc0a85703b34238aafc4c723fc9926bf7782008e8df456e6bc33707d2478431c6905a2061b391cce669b4513e69e3e171003b2f4f6ba70bd9db3c2ac3317c24c161577213a25d1db6c477fd2a03bd0038c7192666249}
\pessHexLine{15a3ed6a001718076668907dad3ba6ff259aaab4e1fb73d442b8a8e8f4f1bc4f32435e7ee895e28eb45ced2ad7371ff4caae43beefa9d876fdf0910217af601759dd1003a62ebcaa93d2ab8a7c115bc83f6b68763fa1261b95a02e94b74743b7eaaea838b2d0db6c9f550e8275e2dc7dc1f15112430e8fa46e934f8f3592c12cc4d2b5d089b062964874a10972072955a9a4868dcb152a1f55b5598373aaee74}
\pessHexLine{e07b6a365f4b40add15c53f2ce2cd76aef663bbf78ddd8027d583225b95534885528cf353c6322e02dcd02f2d9a338fc26136052a16b4e19f2bf429a2139d24a5af6c0094d4edbf1d73cb00e8fd1f65b3708ad0ed39133a707bc33a5712bd13976deacaca64da169159cf67a1f761e04c4738f71c5f9bbe16cc3e8ffff07df2ec0671b27edb0d9ec5bd929bcf67723933a965756be6a36f71b569bc315c0e7fe}
\pessHexLine{b9a0dfdeffb47977aec367e30b27e1a53f304ff70f4dbf936c055d29176e7ed18bb75af5c7a6137e2a6bc4af2e3a32a8629ccfe2555f41b82b1659c685420e4fe52dbbdcc212feec360cf64517de38922da4f99509619011a9609aece35a64485db7bb6458aacdb0c1166beae18e85b447368cb7dcfd979e6098abbd51bbc3a5b2337f29c1d1857491708a7454ed5b84fd3b1182f39240f9232a1a341cb8f90a}
\pessHexLine{4470938073d066a532be51a8703ae7238d1384b38e91cddd47e764ab5d76ec339677e00165dde0c5158f5fffe55b4272fb06a516f895d31b4df9bfe963d0c527e1dd2cd6c44d89bcd863b021771dbb27886a0431976bde3ba0a231c3f8b5d331274f7b67cd13c93d44052973a7d63cf46cd286c0b105741b9eb93bb672ca9b34db773f3c5bef956bc54424d6d25ff078e79746e58a5bdb996bd262347ad6df41}
\pessHexLine{0d0a78c38a27fdcd5a7375d4c8abfc058c640f15ceaf7c23548d1cef636bdee299f3efe6ee778320f0ce1a155417fc6194c962896cfc603cc9c974d3dc78635ba64e3fa6f731f901dd3bfde898237bcaf71bd9ba3a974b1104a8d2b7dd60fd0c504b030414000000080000002100b002e356a3060000021c00002e000000757073747265616d2f504553532f5175616e74756d417070726f78696d6174654578}
\pessHexLine{65637574696f6e2e6c65616ecd59dd8edc3414becf531cc4cd0c9d9d52c4d5c256b4b015950a2cb433aa345a226fe2dd589b3859c749670a48a54208ee1012dc71c72bf01a3cc43e09e7d84e269964fedaada8e66262e7f8fcfbf3f149928645cc3d2f2bce62118048b2546938397efc78fc75c1a42e92c79a69fe05d74a041ba83e67214b980a3def93199f6769ce4fc151e73cd022959e77fbe01def5d38e1}
\pessHexLine{4a17ea8cd11ca4e7a0230e2cd0058b21533c63cabcb9adf8796c178290b956857d7e96928c7b70961632049ca0e5412a03c5356f328034e3f8942a60854e139c0b581c2fecc21c84ce3d3423e609979a8728a3e42ae7637882fc729670402b507ba181219938c7e5866d90861c444e7225d2f0a0c0e5de33a123e02c889a2a8c2aae2360a86c16b19c3bb5881352e6287c0c0f750e5c295455e41edaa2551ac7}
\pessHexLine{a8d3d982d48458685c1243cce5858e88691017a19017c091fb021a9e2213c7dec16dcf9368429eb180b7a2742fcb543a17e80d7e6c543771419524e401fe85705f5c7ce51c97db17d5d29617dce449c3df3de9e2954c09761673f8ee291cc29345c6dffb01660f84d4f8084f4f3d0fdd982a9e402185666ae1cb5425309820f5c4cec0d3210c4a1c1bc6343a84eb177f9668313a0c29cb210ee1a83159d2c4e1}
\pessHexLine{9107c0b22c5e4c9aac27c8cc510dbbd243916b26d1691d0d0a68eb80cca1ad470107d0a7cd805ed8e9c3238c29ae54cf6076fdf36f90b0cccf8bb351cbfa53da2807f0845d52881bbbc325138429cf41a61ab88c99bae0866699ed7588292826adc680195199eab8f836e150efe98aa5fffe431efee9afa131711005316e669afae50594a315dfa3695367dcf5af7f03ae7d6f25109de8753c37ae0c33dc96a3}
\pessHexLine{4d5c6b5746ace410d1d0293a687270be9e8e4d22f8f5766cf91b9886a8661512af4e3e4c5a7a0e7ba54cda522cdfb011ee281c81b5c1469da4d393af38391629966f4f711d9f63e451b5e5369a7dc60311d2e3f1556bfb3420d24f589e7713f83957294ed123e2f4253da2c8dfe17e9ac62ed46986b30f979cfa4367d91b531bb4e82123c1f04646e8a3234b5ad6b10a10ff727a496889e3ef1d587238baeb8c}
\pessHexLine{9d8c698d6fa051958847a5a1732e3de99257b8ddbb8c343a31a87b74d7e81e444ce286b1262cdf1acd1b1a1b5a8a5a4de2f32b7f89b3a786c0aa90a7850af837f69df5bd8fbfc1257723e23134ea906f2a75dc6a73263c884566698df7cafeb06252dc54547bc16c5b441d8ec191a1de4e4fe45bb3649fdc70688941d7e923213953c757852851d0e62459aeab92a57f7d275bce0bc9e71ae66670b6f0ad8ed1}
\pessHexLine{1c7d37c75c31967cfcd15dc8b19080d9aaada325c3112eb23983e7b37f91b2380785e8dec98aae5827334199c669f38d12eb74428949afc4ded4ea3f746f0c311a60bf1d36d61ce66db4df9fe5b7f041972d4d56aced8677006c91f9aa86eb7abc8ab3e463190b89008d05e0ccd0c9544a7e51d7193b28387467c1caca72b806e1d797293788077bb878a7ad6e23ebc063a7f26805fd469d9c5de39eb5a5cd46}
\pessHexLine{ef742b1f337edf9520c31b2885ded4a6e973ffb4cffda8980bc0a69a6a072c76aed80cbced5293c281525b2b9b906b408df5a19ad5f1148a9c2ae2a488ab8d42111af4ef9c9e13f786f9d7a9e72e81af5e77992be5213cc25dbd6bf9e564b632c1b0e9abbb840c5d5218920b2ee93e299e93b5e532c852c4e426751e9b215e444d12d80b6fd45b42ad556317d04345fd1a7845d407ae1d1fbff249b5978f1b7b}
\pessHexLine{6f83a3379e546fc2e7bba8b58be3ade2eb7dbf02ad95ef5febd459efff6d87cf5a53e9e0d8233c3d07cda62015ff6f988a211c38a87ea3b1ae82eaba0ef740f398532f887cd06ab2556da8aae7d56acbc5c8a6d566a892e62d3f8b6f1e161a4939ed4fcae5214c9363dbd64305371dc9fbc189bd1e3835eaf36d53eadac2fafae58f24b15b4b4d5ab6d029be3cc929cf5a3c5e1a1e514f7a766a92655aaec28f}
\pessHexLine{699e20af06674d7ceb9e49ccfdfa9985613d70ae1ddc08520e5f83db74776ed357e756d5cacdbed2b6f12aa05b67eb3d30ccd4b08746d7e1da946f13d59bd16f4833899aca780133da826e2ff894a423f892e93196a29ac2db18a592db9b6d7defb2d0d5ec458bdcb4c211a4e4ad3ba04582f52cb5e0ab9e5df33b8174ef31054548cd545c6c3e00d0a78616a6b53e04bcbdc88625ab91f0c78eb83568d9f529}
\pessHexLine{e51f01e025d7b677d53988a67b2cae351d7c889a4ab805778616ebba1ddcf699b10973b649add9ca76afa026b0c7e29dc6eddfd2e71be86d0bc1ade9ed16543dbf95fc5cd31758fae8d45d7abb5f55c61d43fdea3350843717baabd07ea85ad8f68a63ef31b82d38a6fcd6cf3fff01504b0304140000000800000021006dd28373f30700004f18000026000000757073747265616d2f504553532f5175616e74}
\pessHexLine{756d436c65616e436972637569742e6c65616ead58dd6ee3c615bed7539ca0376256969d5c6ee2a4f662b70810eca6580329600804450dc559f36fc9a1246e1a204082c5e62e6dd2ebf4b27d82def751fc24fdcecc901c4a94d746d7306c713867ce39dff9cecf28cd5775222693a25e263224991679a9e89ba72f5fce2ff33c1141f6244f0b9988726ccb9feb2053757a91ad13f16d5ede544510e2b03f5e8b}
\pessHexLine{5d9157624156a612a1927936999c9e7c34f9033d2bf394b240c98da06550c98ac44e84356f219553502ea52a83b2a1900da0d7460b552a50a29a4cae6248e057c582129989a03c113b25b28ae52b250aca845889156d639151805382aa926190502936a2ace4121e87d62d3e48669528150464c6ea3b8541b2ce4ba9e2744e740565a12cc35aaa567710aa3a482689ac14e511fde5f4c9f31757a7577914e589}
\pessHexLine{a4351b3ba3205be9cd45dc181bb41794060d2d7144d67b3ba9ea4294c04d321050f91cb654559d161a1868705d9159512b7b18ec498395984f4e4e2793bc80d355887f2bba94eb173833507909dcb220153a4283e03dd141369e59e936ac6991c808da4cec5622eaf53f7d5dcb0d7db7a5c774fbd33fbea76998af041ebe6630a67bd499ff89addc7a1e3d9e107ef65fbfd45e6ce9f6e71f8fbe432c4b016995}
\pessHexLine{3fab337a7c7eb09103afb5b325d828b3cd7d76ce0d2758221191f22176978c6fb7b75a4ab98e3ba165a3dd038bca9c76fa7385740928cf9286ae59be55d79eb3a0ba92d9fa7efa5a619cada381d0a6b5d2e131307d7781105c3585f81811e1705c684c2f3c9ac240329bf0d47d84d53033024e0d9d7f411b48cdab264da9f12613d0362f457aa0c64f418281aeeb67f0191fe96271b75e8d89169f1e182f68e3}
\pessHexLine{d1b979dbc3297648333256cd910c3e272e4dd9e41d9bcc88256237cff2327df99af5edbcbb6c47a83484f7864a9b7c68ac81e9a817bd03b014d549d381c960b9b02f37239d51fa549fff0c1682a2481af37761426faaa78dfa83b390837e60f9742fb9f92c074947a325c003d56a201d70a747529d0db41c71bdd43a860c19f1c298e6933f6e38201428c88ee9912c61341a548ef50fe982deeb3a60553d7a64}
\pessHexLine{b579f0e17cb0c35a3170db086dbcf7f0c91199d121b986a16db915e6c28f324d373fbd99698b0745cac0353b5e9dcc860537f6137a9a2ed173024af2b5d3e96c4f0d630c0499d306eba5ee4533daa2c3d21b81921970c351350a6b5eab4a22de2a0e54b775ae9b30d82f33dd22b9ef99fe4fb037433f8d1070287cc5e3c646aa664ee888599e71cd0020e8fb2c4e820ded2ae6e5dd75eceddfe9f258fdbceca2}
\pessHexLine{d201dc95acaea8debefb1bed6624a1974b161615cf252854241254a2b39eaabd6126d9ef6b9ee165cc4be8797ad69a7f65614049da377fba635976c34142e8ea8feaa9abd76ed4b33ac368b372a4b016075011a324bfe90ea53738839dbd7dfb9bfeac4f8bc55cbcf6651459e6fae596aee362611f47516879f0201c86be3678e200c6fce1f6dd0f088536ede77fa2c91d428090d1d9a8f34eb6f532338a9b19}
\pessHexLine{b4ff5a8a551d8aaf78e519cf93ca36ab0c59c2e4b6397261675ad945c70cc049d0c0572a4a815174233060e60a5972999799a9779a548961f408506d4b3e8252f7f9f2ff634e5b9887a08db46d17b8442087f98d05a6ce507b641aac21dc11081b68caa9d22048ef0893f37e67df0f148aecb9369f748a35f790708634935f4ea8b8cac0d069b7c48f3edb4abee7cc750dba4b6cce309673dc0e98e568ea0642}
\pessHexLine{8a7776c1540830b2d5968ad4d788ccd3a2a4dbdfffb5eb68c4af8c15e0daeef6f77f1b6338794612c550986dda87c3b2b04b620ed8c49c73fbf61704c079d7be70e031f1b273976f50e0ea06eac4dee2587ad832863da24b80a2cc37e813260f0cfb83d0d473aeffa26a67beee4e885f6e480d0d6f48e622883523c5b7ac6529573033e20b667fd93b692f6e367138bbfa5ba548f14186d520b54aee32221599}
\pessHexLine{baabf674dd0c25c6dc5e6c42b52dd01d2b87fdc4badc12a73ba92dc1a23f64e78d15b62383a973d07e8eb6e473d70f07d856ab3372b8c96cc78fc6adfc7d3bd10dae35c1de24741718b8a39b609f20ba489675885baa7efeef7f6cc6c4d6e296a31633c015f788cdcd70dccfc98bf1430c133ba9ae003b3afaf3df737897c1ef1bea7bac17e35dafbd1b5a700ec77d733fd45abb3d87b7a0c3e162ea9ec8989b}
\pessHexLine{59e360a0f7874c1fe579372e1b1adeef9231920346dcc98323d3b3d9b7972177dee21f90367470a9f82099c215b34772f42ed5098896c91b53139fb409c0c3b354a2c41efc57a85c98ae6557269360291253dca4aa68893fba68f14ccbab97bc8a366ac3e56990b9c5f0772b166fef2ee4e1c45fe96c86da0e4e9de9a72d3da24f66146145a382de3405db220c499a699fb4c4c2be4fe96370b235646bf829f9}
\pessHexLine{ac8824681b869e37df04c9ac6f8da68628ae06ef9594d5d7cac9d622dffafca64dc98a2f0ff4f9675f509e8a75804ed973bd3d1a6c0f560e40d388079f3d80a6b25d3cf685953e450e2c8e987d30b6ab6b32c340a8a3bcd5571c8da6bee6c02b533ea0632e12999e91d46fd91bec96710bb66194de1706157adc97be81e6860ff9d2f7b4a02e76e67dccfe706c18065d99aec76c9f7580cce879a0e64a540a4f}
\pessHexLine{7a4440718dba126ac2b3929c42d387c5fd9589de2b27ee1e9d626f9b5d3a37ef213518a50ec26cd7c338c8783ef90046b668741aa737da0ce48167827ca3b73b547431e457338dd9b05720aa232ae96684a4fde5a067eae87ceef8e339c4e3b617d15ab727dbafe55ebf192444fb25241af1babc28d78755dd10dec38913fefee4e8f7c7ff03504b03041400000008000000210019d4d488b9090000cc200000}
\pessHexLine{2e000000757073747265616d2f504553532f5175616e74756d436f6c6c6973696f6e436f72726563746e6573732e6c65616ead59cd6e1bc911becf53549043380b8ab6740802c732627925c087f52ad10231561088e64c93d3c6fca9678622bdc9255e18de5b7e10e4146c0e01923c41eec903ec3bf049f25577cf0f47244529b22d8f66a6bbfeebabaa9e240bab587a5e5e4d6215904af24c97747e7a7131ba}
\pessHexLine{904207d1e9420655a9b274d3925f56222dabe45c84a10cdb95de2f2ee522cf0a79456e532103fbe6c9c18fbc1fd359959a7b115390698d97a92c0acaa6245292868e0c4985d22c8863556031e53a0b64586988fb5524f976a645428548f258162448cb428595a4aa50e98c4aac811860af4a0a6295e7a07996555a494d05ae811c7a5aa46196a8f778a5e5348624323c284a514a62b26aaa02c19242300894ce}
\pessHexLine{a52e6443a4c4ee629ae964e4bd2e995f237c41e54d4681303c6f9455af300695c510ab82b80a6b21a74a1765bdca032f7e088b656069f78ce8651c53569579858552cda212fa6a49a1d46a0e16539d25d806939308ca4ac45e6345a34c31a233a1625e198b19255214b0632253a6033653fb522eb09be62256a1d1baf02044a9d50494a8cc8c60892a8c7913613dc6cf9c64453581532662a262552e295485dd}
\pessHexLine{0b4a23f6992ae04d76161b089eb60e2e6482284290e42a97b14ae590d2acb4bc445a15815679f99382e414ce5010d9534c8385b7aec1ca0cca3c734e4560c85ce8d66db7dc55502411456c40abf154a5aa9407a102d1c2c665964b4b02ee6222ce3dd2daddb93224c4b4716105ff2090844a09db22e61609ebc912540f8a5c40b250d9b0d74b18228575aac01ae7e089e7a52291765937b75ed5e1ffaa4d14cf}
\pessHexLine{8374291541c6e175a2665f1a61335dd8176eebcbb500760f4f17012834b94afd2cf7e6422b3189257d734dcf68f5ed9f7f4b976fe4d75267747d45dfbcc5c3af96b9fc0c8fcf545ae2577a7b8525592a931c5ee79bcf6580080291d36bdc73d61f10a7ac7390963384066c848058cbd23cbb91fa209b1e70f634dea06b7a7e4cbfa2e774743d22982acd528ea3aa347286724ab941a00b8304fac27219fcf001}
\pessHexLine{b2bea5d5c73fd2d75f64215dfb3438b13af9f4cc23fcb930993e802234d80c66232bf3e7ad303efdf72f74926531881c83cace7d34b00677313892e6ee5c6753241cfdf0c1a713ef2e7dbeb4d9b5459f778d46eea959b0faf6773ba57319bba7d2e34956a561018ea34363b781ae60b14d56879027fe36ae76c31943d03bff4ebd9bd03fef80ca1d5ec5e5af3b156f01bf21ff702ba8a225c2bedc6191412aca}
\pessHexLine{4a8bf875e970e595c8f1dce6c64b83d94dfdea03fdb43478225d41193a3335c0d614c62dd9e1e8fedad0bbc38203dd04d29a3907ab4f7f40acad3e7d22644b214bb6e44c6ed36b680cf4caa0fd629402742fae7be67161cde60161edfbf484361203dc2500871eaaa01abbe75de851068fb91cac6b3d86555239bb97f24685a7b4faeeef3d0b1a91b1f498264b2c825362ae7673c7048ffef36f57599cad8a2a}
\pessHexLine{6924982275c6f87bfca2679f7ac5d8b714d041a952cd11f58f6201962196b8040c417bc1a371ba1e6e54df67c39855446d525dd4d4ff0f6c7044695b6c3586afd26916873de96ec98285fa862e571f7fdff506dc35ecde236592ab3567c2567cc9a6ce2f636de88f69f04694a34014e59ac3ecc60e4563eb046f5025513cdf51f40e37362c76a2f2985b2bde6e7a3584ca63ba1f4b1fc7f574d84b80c1ce7033}
\pessHexLine{be1f9916acd971cb55b5809c1ebb41d9d888d7f96d1c6c8816bc7ce42c6ac791fb58514d69bd5690b6f3c246609131faf8a73e1dbb4cb8bb2a9a8d3bd3e24e1a86d73d8ae696a58d7dbe1026f52231971429eeb26e832b97d00d963946ab8e32c8066ab1e021f5c7feb96f15ea6ca5cd15e996871e2cddbeeadf538b46c07d94317183de82879b5bc23cfff90b2a3070810e5fc60ca5ecceabfbc1aa9ec6aed5}
\pessHexLine{6946401265c9f986d1ce353cdd8191f89fc67cdb19a0738149794b8f63499c63c57e6dce8296fc7aadc7d90179f499e1de3ed3040a5e03127df67bf61bad149d66e3962a4604b3740d706ff5164dadd114e9a6d62455dc48b3b1271a1b1ce588ea4b3f76efaceb4ee71283ab9688a1145ee1e53cc1b1d7540a463c261b96f1d29edaf00907a6e792a4d939abe044e3bead5633470ffb1acd226c84dfb75b6cf5}
\pessHexLine{dddf380d9ee1867fc5834fffe0b70b64192ead4927cbb139eb1014cd1b0b479b6c2dafc7ef310df78d6d81ee3d586d0814707bdab05a6366533c9b947c74b0fafe9fd16248d1123f8be5eafb7ff19ebc6f9e86a8db6cdd1ccded76b3d7165a101a15cb24012197add1fba1890756e06a47f442cffdeb1b24e60b186ff5438b94bb73ac476f83256f757f7d9e5da0ea01110d0ade3d708fab54cda18ebd433c41}
\pessHexLine{bd72fbfb81b381ef5f6d60c146059bce59471fe63855c4ae23327409697d2c78a333fc6f1246de91320fe9ebf6f2d87a8fc7ba6ee2cdc608441c18e263b369978bdb1cd8d5319bcad84dae36cc076c692ce44bdb9ac7725aae0158c72a1c397edb476c8440d7d7ba0615296ef9985ed4efa866ecb1b5af662a7593d91e99ed3a1aebf699e54d366e4e19593748502a7b32b6e5dca3d351b5607864245d3f765a}
\pessHexLine{23650ce2c261f5e903a272029436f838a9f15100b1747d333137b5eb2cd005e07448cfd792653455311f55f084bbe0f9d601adf6312ee9b0e3fc2032ed9115f53e24504c228b98899c09af8b9c02c0871fe812f18f9838fc74d4e184718cfe1d5446490e059a0269f7da3dc3469a4426632b8c592efcd1d1d69713bc64906d92df1ec2b718604fba6b24b02594e1c0027a3b53c0ff117500c283beb1c4a84987}
\pessHexLine{4f0e8f7ec6ea8bfa9309854b11f2b715a49f1cd19bcc71a94f916271830eaa699e322d82587a8c4205625686cf6892819b71e744621659fb98d09cc9f63f8bc8bad52fccb1751dbdb5aa6323443b268d6ba57782938bde6b3e5dbe4654b99365eb73b4478388573ec59b937aed193f39ed1ea7bac3d5fe916b2ff62db035644ece40e6c43c3b42017a08c1065a0f6d33c90759ecac1a0bf740db5e72d94f5a9c}
\pessHexLine{dd5d9a96e2dec3a09569e769cbd8316add55cf330f3c117dc8cea3516ca193e07ffc5e137acd81e4f4749e1863986764ccd54c666994d98dd8e61302844302fe648a479de964cbfc7e65b0c419e08e0267bd826c4fee31c5de3ddf234c7eda3945a3c7e88ac80d72111485a4b7a4628431cb7e4353c1721cbf68d8735383b90b45f992bf6f8ccc02ee77791e05fb8f7fc234560512f3e390b885e471efaad96e}
\pessHexLine{ebf99ee346b36be739e9c29e936e79bbb46fb7cf2dbed3d4ccd31d459d3f6fb27dcbe55adf529b4a385b756c3c0488a2be3746c3f5ca7d8e6687f404c87bed7de7ac4ca317ddd90f9835ac82bfc97d5d57b50e4a63950acd25e6727b1705a976f6486d3e149deadab66faec9eed474df7a4b5b6fd934321dd9e6f3039798785f8beb7912a3e59d5f45ff07504b0304140000000800000021004b4b7e935a0400}
\pessHexLine{00280b000027000000757073747265616d2f504553532f5175616e74756d436f6d706163744163636573732e6c65616ead564d6fdb4610bdf3574cd10b994a0c92630a1715aab60864a089ec8301431056e4c85c74b9cbec876335ed2d28901c0b143d062872687f47ff897e49673f444a95ddc4682fb2b93b3bfbe6bd3743b6aa7602b3ac732bc12be06da7b485675f9f9d955fa9b663959df2ca722599de64}
\pessHexLine{d9979778d329830b48f106c366963d1c7f927d0a130914401bdc8a0d54acb34e630d55cc04f55eaaf3064123ab3760d94a2070030cae9970081d33864e5905788d7a032f1cfd963089ff40877aad746bc0369851005f738a5e719f9700315d35c0644d69b4e54c408d95aa7114d634122269805bbaaeb28eb63bad569855ca498bba84a796e04acb384549453508e19118a285cb2b503ae1a52063b50b059570}
\pessHexLine{de107e6e3282046b7e83f5d8d7163271e9980f02e78b5a6d3cec9e91178e49eb5a0281440eb368ca6cfc30cb246bd1500446299ec7b0a4c8a4aad0982c531d4ab845a56ba679c0f8ea024e610e337802e79b0e1ffc049793bafe562bd7c16c31c4e5538a3823dd2ca41305e49e345a9ec1f6e75f60fbfa7d9165b16092149e7b25e6689cb0905fecf217f0b2418d1924219fc0775d28fd829602cf86d6b6af7f}
\pessHexLine{f57e19c3dc53e4d960223aa125020892e03f10534c6bb61979c5480b4f7d888c9a45b1c749ec5e3b62aec675b2491e75a2c2483aac0782ca671ac91b74c569e1a3f4155a5f283d68fa3b2fe867bf3e2aef84f00b8a5ad34d353dc2375ee353a5be775d29c21fc88fee0900664850d64e8280932f20909a4f4b816beb774451443f15740324d27798c6302d35bf6a42a42e7cc8f6dd1f7900517259e34dd9b22e}
\pessHexLine{66e73e7bc854d6ccb24bbe288a9268aaf72e9f96b1152017239f6f14eb29a332db777f66debf4a631b295c26c9fe0b93b1aca8c834961fb3a5685da4eb61fbe6fd5e01a5211310b5578fe13378141538263d225cae822c4b58465ff9d1d2cf1e9a68025ba48e0e4e6c98a111453612b111a9f1aeb972867c56a9306d0cb6d46cbc32c14fff2424d59b7b019fcace59efe8536eecbd28c8fb4469614857ec3113}
\pessHexLine{bbe82424801dc2e323fd09ef4cbd16918509503fa3a66e3998422185afdcd088894df6f9c130f393582aca861d523ff6238b18effa16d34efa16e11fef0e8dc48019e8ca67f0d76fc4cf8ea0b878d07745a8279d1bac6eb537f36d96d2e523fff3b8188c3c00bda79b3f8437cff7383880b13b5904c87b1525a717a5a1894f76ef754d150a9457b6810709e22d7d1018596de820757692ab07fa92db86767e04}
\pessHexLine{c943bb1bb23e5c0e281761d34bed29d474067843810146085692ba62efc42894eecb58fa63e991d0ef3f46d46165012ce4dcbefd3d246dd83542e3311fcc93db450b27a4f093dd17d2777200756850f2807fdfa69741220056ccd2cb405595d3065648df0898deb583fd7b03a7069cc87a4e96baa39dffc50377f935bd2892c74ee0ee46a7c80f3968b0f101dcdec9f7469d9c7b58fcf13cf91f1c3c644b8bb7}
\pessHexLine{78d87b8e25d31d401af5b48d8ebb346d2d7d632ce8a38a3e0d028ce34eff98613b508df40ab9fb63eb6f504b03041400000008000000210077c46fe7790d0000b532000028000000757073747265616d2f504553532f5175616e74756d436f6d7061637453616d706c65722e6c65616ee55b4b6fe4c611bef35754900be98cb82b253682756464b5da451658af1569010b1604a287ecd1b4cd61534d52d2ac13}
\pessHexLine{20400cc3b9e58120a7c039184802e4e2bde4eedcf747e897a4aa5fe40c39a391b07610d806ac61935d5d5df5d5b3db339935390f82b219e72205312ba5aae1e0f1d151fccb861575337b9fb3aa513c7b24f35c5442166bbe7d2467254beb8769caab6ae8bb7d5e54fc617e2695a8a7b367ec32087e7ec2af4a59f153b0df573cad6999e0ded60f821f825b1ff81551858acdca5c1467708924a09e72c0151b96}
\pessHexLine{436a16a7f1823ecc84a6c3d43c085ee067399fd450b371ce412019e40989b2228374cad34ff0b72c521ec3432815dfe257a2aa69153321759bc7a981e275a30a9c2066339e0956f37c1ec307c88aba141587fa523a9ece8d5c704f4ce13215a8a6c075f239c80bae02e2be9ab13ce70a94389bd690c91913450c7b8218875cca4f9a72a4b75932550ba499f154665c8d34effc0a570a2e582e3246bb05856f91}
\pessHexLine{3430983479de321e03c9403675d9d4b47f56e05c14642a6a988842d4282076390a4491e64d463b47b660c2448ec2afcc620cc9295ca0862a652895aa4145f3ac32aa28951cb3b1c8453d87ed7b3b6fbf13075bf782a060335ea162f810528e489928884096bc40aaf827c3bd9f7d5072c56aa92af342c30645023dfcc0815b15d5953e9245ad640e475adc8faf78da68286922abf00c9697fd0e5e2c060157f8}
\pessHexLine{05cf91990a65ac84c6c2a7afbf86d7afe001bc9897fcad5fc3c91351d4f8135e7f7dda7978850ffb3c45bde0a4c7e7341090c2a5e23398b13291252d916821225cc31249d28ec20ff40b241745104e70d40fc0f5e77ff44fafa200f09f70fa922b895f4da09005875dfdc7bdd3c8c097d75ffc06ae4650c6975ce32cace48cc35504d7bffb1bdcd7747129371ac5a23aa29fbb50ab8647f04093f3ac22fbc469}
\pessHexLine{0993083f71c3b8815d18cff15375092776344194a130477dd5c52404f3f614e754e8278c699cd04b37cdca33ae9a9995d808f48e47561096d584763dd26cee4999c71396573ce1e7096d60841bfc13eabc49f9d31a9f664d9e181af4df84651971d0141399676e3b38c0ca12d9410e2a5e6b0652599ca1a54e727c29086a7005d32b7c18cf93945568dfd39728ecbe9477e13e7ef5cdbfcd2e4fa62f4fcd2309}
\pessHexLine{caea0829e951238920e068701df875f0774efafceccf88bce7fc23d2fdf9297c7a0ccfe0d08312e978241e2f01f1b883d243fcfd1c05372bd1680f973e3c3cedac1aee23f12374183598a5c28fde97199c1346c91fe15b33a0b174fdd9570e81f6e593a6d026153f2d3e26e3ba20a79a21b442f2cb4f0b744b151900da313c6be7927ba8b905703e821c7f7c01ed9488c2c4163cf6aecc382c343004e4442aed}
\pessHexLine{3967432184ab18d03f216c6895c6f8f98c4fd08356226bb836c53d23ea68c934dbbd5fa2d3e7c8ad55381ac0843c3cecbe872cd4e9147f9273d4fbf99535d0f7601bb6701f7f0074e2abbc526cd9f8d010de8f11250d873d5096968696226a7722611826ab29f899375c076ba97f1b480fee40c71d3495b1a510cf4a05e1669c24644a394f8894672aea6dcb2cb12149bb8fc13de2726683dadcfa0ee5f45d0c}
\pessHexLine{bec59941d28b3678fba08d818760d48dd02318738417ef64192ef4ce57e18aa61f30a134926aa6ce78edada687b043f8cf5fe0f04d208cfe6000b7e91131e000a12db0634c609952502d68a3228ab7995fc5dbf49f9d6f0b67a567a28ba50492a8cfb7a1d099615949ccbf9bc364311661b69325f4b4881e84096653089e4e4ae6b22de2434b51894a521a6850655083de49276c424b5243c83823fd96a43e80}
\pessHexLine{991035858f87519b2484c7049c631cd9c5ad1984b89c70b5c246377f5339f558e96236a1ffce49c86282f18b528939c2edefde0caf30f0b9df73da6d61e68438791e01c710ad35ada92623d407d2d203819ca137ef04b88570b661f84261fa8cab23c8c404dc75e20cafe6f8c38ad206231ce86a639df55052a4653477a9d3d51c4d8204843f761665446f76bb8f3bde4c6c46d25d96d5404aa87424b60f9457}
\pessHexLine{d0732226951e3309f9f4422f8d6fa70cc32d620de9daa489d88b45f1311883334907b3f9d7f5e7bfc7af4fa1a9a80ed06490484ac935b3fe6ebd8250eea68ec055b594da48be4225268973613fe768300fd0ce15476b41d3e8093b8adb926c21e35dadd4568db773852645768a0c37c5c0520eed752ac735c60fb8fef21f640498cce29f29fdc5f4151f6a7aaaafbffca73160e8336be16bd79e2e73d08adaca}
\pessHexLine{b1b393a9cbb34f3abbe8b310a39e8b8af888abf96c8669603f9a19aa1f9a5a7ba38866adc97b265d42840b5171953cadee7ce093f158607aac078c97df4c2b2e2e45511fbf1d602eef0d4343a97b1803e81a7014a27055d737ffa20f6e61f99187594fbe2b65b3546ccc75b5e1e1666a182ab56c98a38ac7972f12ed3ce805e036fc6ab09047e1c16058f57b0dfbfef5663520b3487958171bf88f0135b9caed}
\pessHexLine{ee5ea4af634b8eba3a5486fc16a31adacaaa7067677787e77ed86b775bd7157f8de01e6cbf8394be6a6bebcd15bf506e2f4f1b0df51828e3c1ead5169fe99415677c88199d396aafa9b3d0d15d933fe8a5526ddaa45f7792a20517e718bead93232d99cd197cabca0638b3503fe2dcde8d7af04e4dcaf710284aa257cce5e5962d30595d534e026c52634a45f853925ee0879469510058eab0c1185d2e151b2b}
\pessHexLine{8a0753b2660f0de1b5b5e9a29f2547691c6d5bd6ee63b9d5f1a66bca881259a31936495b2cd03640aa8ada9e576f0bad5bf55bf9d6dc695f7e7d66f76e70a5ae3fd42365653cd431e2e73d872b6f74b82756eca7c1a2c087ecdc0b7140f8dabf5af1b54d2f0ce76b9cab86b4a97f7ddbc4b7dc75b7dcb6d94d6bfa9e2992f5a8c46c9e36241b44be6fc34bc5d08034acd721e14d786e07234be6fc189fcfe167}
\pessHexLine{be6e4b99caa8340aa7f4e57d7cb3e7be7d42238fb5f51e283911c8b1b5e5d08c3e918d125cc528c55a9866d3dc612dd24ed3d3da7b82b4f6f4d80ebc7577aa43d162e7eda570b119b03d864d25601b6024e20eed9f6acabe416fc5fbc8b4fc499771c9b28c67b669efbf38e834fedb068c4d5f5d4fe8404ff52d794b2ab19c245e9bb61c5935ad4281a57c5fcc78415f2763d9145985513adebef3cc9d38ef34}
\pessHexLine{a2007183038edad38cb3dceed82a2f41a427729294e28ccb622a3bb3716e04882ec213e28068ef78a97b7b7a3098001845b6c7125d51baae494ec74254db9d2c7f9e60f8a1f2dd4d3ab57901d5721bf6d0bc0e4e75cae7d875fdfc65a08db4df73a67bcb163e793837f5cd76f2479d06eea9977d4d7560a73471ea1513271d63902d5e44d557856e273b88c21d1aafa6e571bf557b70674a6f79366e933aaaa8}
\pessHexLine{83267b644182b995103a8982560ec6a64e17c122e066dd698d65e2e2d44e36391a69d4b6e8c2db357f753f0fbdbb3b7972c3ae29a8cb70cfaac1051dafed68fbbbd921e3ce5bd92df74c6e16e0884e6e45e6c5817f7d8b452d3055d13aabaa9bcd3356e5190dd739754c99131bacb9f66b2bf63e9d447d2d7735eaf458b45e8a949973a248848d42127d108f9b0cefdcdb8f5ac3d6b2ea245c39d78ddcb03bde}
\pessHexLine{14e2c226bccaf418d19654d4f1901d020448edff281b713b09daf6ae3bd2c7dc2413294371a7b9d4d99c3976c76c9a2b8129d74bba5ea014c362b1e0e61d5d3a207d2b4c9144c17d973765654d1238b44dd8d024fe0fe048df52684fa6e30397113d8b867b5d8bdde0631386c3a1fb19f179c3d5dcc1c9ace88a9cc8c87aa8f1e3795d3aceb899e1150dba6ff9e0c31b417b0460a050d3e7e1b2e887c451bb5e}
\pessHexLine{5e647cc8e0f9c81b24ffbd3c3e19b00377ea71575b7067237a576bce47365112e26993cfbee35392d5e6f942f3f3866d73b8853be81106847373177748ff83cae8367257cbc0a4edd9c642e8f65434afff9bbe4a5f850b3250f6cec3d194297d438dee86b94de880438f155717e815e8a53e57b467dadc652674db6ba128ef0b2d517c8251aaea896540be96c375153b06ee5dd8a85c253f42976cf4360fbadd}
\pessHexLine{337b966a37637a66742c4717f230be2e5dd61b8154fac69dbe67b7f6d247dba35b6cb2f1d958176ccff4b596e368d3b65bcedd5d43dccb6aa17817a4bfedf4347a8da1d53237cbecb53e27575d88995e96dd48aee2ed11f8dfda7e169b419dfefab04cdaae1de5ef872636eb33d36559d976881bb63778f6635e18ac5836a8c916e6a61cd0e42237937a40adace2e7326bcae8bbe816ae40431faa660b37350e}
\pessHexLine{6d9d956eded25a567fb094760f3338c235466b0cb9db735fdd8d1d32c84e23710967415bb65cd08631c67355b0bced2624b998d4abcb9616454698162fa87c02ab46294eba8d002cf247cb67dd8fcfedfd3a7f566e8ec9f9c231f983bb9cd5df747cdecafd0955c431cfc5ac03d67a2aaac871a13ddf0d1dda47eed91585f67be3f0096f7469e9722ad2e9e2f103b05c7196cde9964a56e91bbdfe82702718ac}
\pessHexLine{347ddb6958ed16bf4fbdd75bbb89ff3b8fb079c7c1344e3bbdcf213f5148354b0a2c146eb4dfb6ad680f87fb377b16ee7d8a9a2e8ca3a0b670b3306e32cc9cde05ceecd144f7ff0bb027168d2e9a4876cb77fb16cf2af4d789a79f18dadd28d441b4434db8a21d54305404cb9f3a6a8f90d93df891c6ead2a5f5d8ac4c5f1cb629878662db37fc314d3ce42c8fab7374dd44ea9d9f2c0c850b0678b8f2246017}
\pessHexLine{3667d9f4ce49e37b9e90932e121ade4892fa8921b525cc8d9cb2a9e84d552f345be8eef39aff5be0bf504b0304140000000800000021005cb8f5aa9b050000281100001f000000757073747265616d2f504553532f5175616e74756d4572726f722e6c65616ecd57cd8edb3610beeb29a6e8c54ed6cecf31c516dd14db5ed236c1c6be2c5c8396e8150b89d492d2c64a36405004417b2b0ab4b7dcfa64fb249d}
\pessHexLine{21298ab6e5cda6a726482c71663eceff8c4a9535054f92aa5915220551564ad7f003abf342aca6279215ad1166faa3d225cfa63f555cb35ae9e95366447a40e8254b6b2426df9cf34da50c5f80e7331c094a26c983c917c99770aab5d2c0d2b4299b821105840426816f78dad43c4381cb86cb14d53ba1d30a41440d1aa9da10bb67342032ce0a14cd805595561b51b29a83b2da22a30164ae730e86953c1152}
\pessHexLine{d402d94d8d4c5378a652920d7204bc528dcc0c1956b4c0e0a250ab4ec0d1dc5dc953a5e5845f7159038aafd84a14a26e1dcb14ce9a0ae585bc802baec55af06cfb1a03b5b26a3d3f3d3b4b0ac532e225e4ef54a305d7900a9d36a2366873c9040a30f449c5b4b50e7d7a6171a6c9e4419248b4cd542c7570d3170d9375535a2727c915d382ad0a0e6f4ee109bc6c2b7eef2d9cbba89e64d9b7aa2cbfd7aaa9e0}
\pessHexLine{749124195f77ae85d10cf96fdeff05371ffe8453f7ff18469d0f9fd05bc490005cc34338fe1a3c873d90701f1ed1e10c1f471df4ace301394e12f483422bbb8b971275bbcbed7801c028b78cbfbd43fccd11dcbcfb9b6edae02f1cd31b3da19c7468a8b195c2c3015d82903fa1f727c7b06a5146c8acb1398ce8af449d5beb5e73adc838bd76d69a264d912e723a3498430cd30ff3e8dc5f7604f96c018da160}
\pessHexLine{8b9caa61022f310bb8ad07cdd75c87ccc0526a50299ff2571c61525556ae3a281dcd1430f8bbce7350e8bdf9a7a3f786574614caf9e6e35bef4f62a1932d37dcfcfe0f3cea3c3edff1f87cdfe3fbb181b68f0e4c6c3eb41d3249e1591b499a9a573bd76c8222d69c082c2840546f9407ba53e011a23b9d6fa703014ab807c1537749078a7c88f9622f33ac2239bbe2904be7e85b2e7f14aea43ffa55c07565d2}
\pessHexLine{4be4f38567e21bcc1db0718cae3204e4dc1a556274e318d589f81bcb7fb06c8721ac3c36d5d4ab32e8ee916d0ae341a77b9ab7dea378a4c3ba4cb6db4bac1121ddbf0567be8d33bf0d278e84fb6323bd55e28b2dba0b05456a699ad5b27051b3cf2ccbc20b2ce9af975cee25ddfd38fd480e71f00746f85b6b86c301a325720ca00918c7de955dfaefa4300e66932f5366eaaf40633b72bde8ecb2611afb0be9}
\pessHexLine{8593738d69bba2675688d7a1ed00b2d023cd141c7638ab6c26e2c4ad1bbd726329ee4cc6813a635d7b7a83dd805ad05b2cf48d2b81beb831b5f2d61db6d1a1abdfeb8ef567788ce1ea78f0edda323e4643a36e1242e6723a13ebb5f5e1caf481b00f680bea14184d53a2060f4373b259146ef351904a4a7e817e2600ffb21cefbe275141dca6fd714f0d946bb466b477ff78af25984b6b89b93cb2a6e152e51e}
\pessHexLine{d4bad3832c3a02242c7188942e4997bbbdf7f06d2488c9463f0173a9c5455e7ba7127e043a1806908590b88dd4399cc73e1a59b6f122da55fc7e7266979a9bf7bfdae504d9dd04b42c7655a1fdeb79b47e8d70c7fa05774d4a2e1a12cfce517861279f5be1c2d6f211754a6c3be8442c830f872b87134933576289b956ef39e93167c64ee9c6d090ae5fa9492d70099b589089cb725a11bb85309ed4a4f4325a}
\pessHexLine{1abb997d48773f117b320d453712bbb34d3c496dd0428979e9cf2cb33dcf869ba86d1f22b67729427a1de8097d33eb4ddd604bc37f43a41649edb8af6c6749ac65e01cd832a20aa2fab9f9f00794aca22272a5e1476807e13314498d5cab22dbf30052badc76a9836b357d006576f07363a050c67654066b1a2abcffd489bf5bfcd63fb8d90d64cc5db63c17ff8375f15f77c0996dfa9fdcbcbb8d7180fbffbc}
\pessHexLine{357e66b1ed6e9987cbe7c0fe1296864f0bc64b495f6e433baaab8ccdf68a393bb8626225b09dedb26776f15e04d4f6ae8beb006abcb36ea3562473a83f769e08b141d3f2de4e6e65b7be8266f15536a57d226286f94d78ab70397e7fef7f41ff0b504b0304140000000800000021001f1dc148771400007155000029000000757073747265616d2f504553532f5175616e74756d457863657373457865637574}
\pessHexLine{696f6e2e6c65616edd5ccd6f234776bff3afa82007b367298e251b46208f36311d0930203bde680e8335e876b359246bd4ec26fb83232958c0b103c37bdbdd6090d36283c04092634e4190dbe69efd1ff497e4bd7a55d555ddd54d4ae3783f000124bbabab5ebd8fdffba8d75a67f32ae183c1a69a25226662bdc9f2927d7a7e7535fe4915a565b5fe60bd49c442c45129b2d437eea3398f92ab0886f1dc77ff}
\pessHexLine{22ab72c1f34956a5f3a231e0e3a85c256236feeba88cc69f44e5f86a9b9783c15f7dc66f3659c1a74c0d2f782c971f3c3dfab3c19fb3f39b282e19bfe171859759b660e58a33b512dc887951b042d13478be12055bcb9db2384b8b32afe2b260510a236173b128599ae5eb2811777cce1649b43c4ab2682ed2252bcaa8e423b5142f06b84c0edff342ecf0db2221ca9e667914c3f49b3c5be6d17a0493cf59b4}
\pessHexLine{81d9792169b31610e98ee7051f6872cb3c4a8b05dc676526c74a0ab214890536a53c2dc7ecf90a7f26892870c37c071799c03d0c80155594b04996a76c1dc1be253722cd1f58506d22cd4adc330ca9d670752e801162263938462671560045316e6b09f780b215cf395b45054c850c9f8b354fe5fa5f6cbf40928000fc4305600b918a921f0dcc20b856f035e890888b31bbba4d616b85b843ae0ae0fe26e79b}
\pessHexLine{28975a45ccca67023891df1e494955c5e02717cfd92b51aed4d46c09bb2846f8602cb9404c8eb30266cb612591023f604d392d671968ce32a2dd1d3d1d0cd268cd8b4d04fbb3d5fb5ceacab956a5c120dbf09415317cccd9442cff66c361b62c2fe886d72806bb2817d10cc4ff775b76caeeffe1f5cfd8679ff09ff23c63dbe96030e70b295336bc81db3ffd389bb32dfb9f7f029165490057f0939d9eb19bf1}
\pessHexLine{096af811fba0a1842416c98b8855a990cab23db2592dd239bf31921b33d8719aa5a840552949432270c22b9a6c18d5a4dc7ff32b20fa2b24e50a55850d5b349e0d185b5429bb61673f666281a4a2aa82e8e0eb317bca867f0b4a302ec07c19f1e0ab001e618c2705b76f0e8fd911fb3043cbbc19a3515c6d9116982408d4731db30db235186acd57d8329a6306a2673832dc866abed3d602ede9d8197e3d63b3}
\pessHexLine{5b20337fc53e731f09b3053e3362f2c9759584054f16216d01812a8e8a12d64b53be64db0084ac49a9791c4a6bf4315a7266b8c23bf7df7ec9ae471e8e5c07ecfee7dfb163e40a4d64492f42fa8f0dfd55bac892390dab47a98d5d88b4bcddf031587d08f0340ff1d7146e1600c22c4b935b77cc0c243e92721f2f22905ec8b721202600c8fd37ff98f37915f38f104e1a0c9b8b5d635247288d7b5e6ee39855}
\pessHexLine{04b8ba42290d4954bf463efc337b9b364b48140244842801908554873180e536308f8305acd9f0da301e782859cefc7c7e6aadf5233590b1bd3a7b0d1afbe4b0614fcdaccc5a0b4568afadc54972f3695e51cd94d28dd79b5caa104c3fa567002a1493437c5e72c1b0fd33e404686d3e1f017bfdfa8aa0d3adb48a87eb28bfe6f38f7114615a532d87f7dffeb24ba591d7dbb6daba33fe601a1ccde7e11d68cf}
\pessHexLine{68d0560dd4e7116ba9b022a7e0a55c492a7d272b131e6eab28474ffaa628007c7bf7400998f10ebcf9c4dcb0b7b7b51e3ed332eab23688cdc8dc30c2b9654360036e562c16f75f7d09b305e0c8f4d43893c53118061fa0c9d675f068bb800dd1bf5cb3103d8cd46b25e0c8d15d3408f06aeb29ab0af48d2bf298cfbd2116831062447e13e32a0846aa22cec5a67c0ba243b14c311ac4480a6304bfc754136128}
\pessHexLine{32dc793da67ba5f69439ee43123e5f946c07bf3bdc9ad69e7aa9b0805db261ac5d957f65a90b367d31bbfff25fd80e6d90be5a37774da3abef290559471bb9ee94e8e73725cb5d13fb548c714028850eb681dfc1b2d433127ecc6660cf0a49ba69ef020a8b698818e8a89fb08eb138c46cad56388aea54803d5ed0e7a7105486101c167c0701d3ce3cb0416f717a30390aca3b4677aecc1c52b5e9d8b0c5b795}
\pessHexLine{d8c10cf831c6b842856141a0445d42dc732dbf13a477aea5914a6e0df07e5a1b894e3a3219d762f00df174c1f31de4292a9328b3d2ce27a4657894749f78e9bead83284b7975e78d5c1c95346eec6058beffe617cc85e69151c3ef21b258089ecc4324cb6bb2b6a40fb4d71e55a9d5cc17ba4a33df6bd0eef4c88986863cc6ca2d26fa08abd949c17f83a5e69130e5d2f3be4561cc3e4fd3f44e411dea151da4}
\pessHexLine{7cce4e9c10bf9398ce98be2174c61291f22847ef331329d9ce11883ac72870559089516542256c587f106535e7c5a9af3e11677c0139a4000754406ebd833c7a8e8af8c5bb932f3adc9192e0076662d0228fae0d2726a4ecf44fd7e89fba55f01c0680c37a17f63631aeaa4d106d45e794fb68e9cb2eeddcb4bdcd7336b15ca5bdaa1db5f6af3f5ce1d70969696730e5ec0897d5216dee017b10be4c1f8edf93}
\pessHexLine{7c02a50b9ca8cb9e6cc4ba6230cbfa5a3befcab3ba106fbfe7fbdeb2ac39a4ffed54dbd618cc700c672c53c4b1610a616013dd01655a1bae734393e348df06cb4f1bb88c16f811e26089a1219a9c7269c87955daab8b6a6c2976aa3a57a556f04842eb727b345548cab247e15b906f0cafa96590ad8e18e62832e031f1e339858d0e4fdd684741cde9a1736bb7e2cef9c487a1c1fddffff76fff4b7a9b3e9ca8}
\pessHexLine{c5aa1c8a15a290527759c18879d4dd49d114b5fd3ec9558b424ddd08a7471dcefa4fc011c65112cb5542842a0f355ee992709f48106bea985232cd579a39d4173159005e003f81c434e609257d23e01b27f6a822260592793417f0112762b341b33491278a244e2a59e28c4a866c90155db89ae539073fbaac406f78d1e10c714636bc337651fb37b168c2d29d9516cbbae5dd40d526ef70f3276e21a7f970d0}
\pessHexLine{4ad6706dd0066bf9e1eaae8d86774ef64e14df012fef8c6e580a87772158bf736d60da5854e3acb5ef2604d332be4a808a157100ae8d56079fbffd4f3a14d8c86ab6fc9d732c978702f26b943f693b2ef936a85d6b93a418101f4539e4dad613730f7507f2da401563a89afe35d5104f9ed0ed49466e85cfadb0adeec6099faa11da4d0d3ad6900e77359f5af95ca31482060d962b4a88eeca5bc53edf76022a}
\pessHexLine{99b09a89266373b23205f7d6e1c929039f2ec0b765391e0be5b020dc5973ac3a49fbe9b19e0d9f7fefa19bf642649dde480ef36857ab0d21070572767ee96e43c56b75659ca4d2a8c90fec649a8eb686b66d85c1589ec949f16925e8a4b855ea3b8cf846d8e9d9876dbe0e975b4b86c4f750f3bdde4817d1e0c81e10baab4a6577a1b24bccede2656b9f20ae56c0e281abfa197b347abf2c5de6ec78e0841f24}
\pessHexLine{540dd221d27e1d28b72435c22a10b64e5d6720fb7835024c64114e0f9a9224101756a92823b0af575995cc3bac2aab4af8792145baeb349baebccc1b2aeeacf8ad1627528bea239d50ef4a5e7ddbe9528c7f9d7d257a65453f4471def27f3573ade2d3be7de3384b2aaa08d5e4869db4d5a347cd7ad7c8e6fbd497109b33fa8f099ecc91bd237102cf3d1a0296476aa1b24f61cd0e319b0c639a8668ef142b13}
\pessHexLine{32c479db472828f93c5b63c2f3a199b4975c0201936f74d13dbca42370670732817e091bf95627acb0fc92b3cb5183613501c31c1453ad2685f452a6da97769d6521f0e81bef2ec13eeb728b6e08a93b20a81504c3cc523652507c5940e8cc9d44cf52315cff20580422e212db41de041ed55c1b15231ce01f80909786d5f2711b7c24f51ea7a2586925822a3710297e3fd16eea0988eb4778fafc4409e18374}
\pessHexLine{099ad335a57bc4698577076dc4441974fc6f1f96ba6989cc458db1261c30dec4fd6cef4ed4bc0fddcf1beda62f51ef97912f6da7731d37c872bda907c31b8939f946583ba4dd84c66ec051860d8208682555ab8d5199fe00084753001526a51b4305f6b658be480c7b006881375e07d8bb49cd99834a2684effd9110ce6f4c7ad451f9997a5c4577e50137f7d83a43bc9240197766ea78d8d7dcef13e4823993}
\pessHexLine{d389048020b79ae680f0020131e158675845c942f66515558cdc585489ea264b2d508654a3e26e69ccc16f044de0d3abbd6130c1dd7e77f37b0357f5884de1be2af009ae689d0e1ee8b2cf6b3fdd86f416a9fb70dd25a3d7b9f64df3c704b1ad730a8d29609d70e9415e5121ec39852dac190f38e00088c85e5aa5f84678da086d46929ea97be6792812b44a194e15121b2a6af53c40e7e27605c255c3337fbb}
\pessHexLine{54ac0ee21faed90d085641a0acbd54eba97b20aecf3328b32327a133f69cad72ca23a382170e09cfdeff315327755408aed698539823126bb1545759a89299c8b265982dd4e11f5c5800225ae6d2e0be3a238c0355eac4db59817d27b215b6c65893ad6539e692a478e61c501f13a673d3d419471b075deb283d34e48430a8135e3758763a1463eb60fdff036d8912045cfc8a1552f20ca744243ef010248e10}
\pessHexLine{be8fe5638aec5f37faefde819f72a9df177aabbe96634ddd53f617925e5fae65699707902e1bc73c0f705df8a464be8ec1e071c9780b2fa48bc781967e913692727540a4d2a88e00514af592d6ae976c3de00b17198ad7d077d938e6b8b4d063761bca924c6457a64f61c859e7e125ac855de8c5ed7a2d7f483b2fc3259878d03ef8bf54da539f51962b514c3152728894a0bbb7b54da5b94a2131487da9ca74}
\pessHexLine{1d61135a53ad1a8eafb1d4f965d079044c9416b26aad8af042d63754651a3f6aa4cbc57245c381ede344775ce220794bf5dae19470ad765eb5de5c2965a255e577df30a3f803bbc65d37cebf00213ebfddf0273f33e522f6c25b61118555b0f8ddd7f0dc0b8968bad57798db7dbfbab91e969df318f0190f20d026dd234dc0ff52d0bb20b70c26cdbddd0eaa8ca06ba6bec50f2c9937abef0e31948f7c9a670b}
\pessHexLine{010bffeeeb804d7aa831dc800766d14c24b8857edabc351a6f41c866361232745900ab2058595566aaac84b2b21256a97679bdf428b4dea20e6ca57074c1107b3ed90bddba810038d1a32ff08a629c6295625c939d0dd90675c3c377122e0704f907babbfdb272bca181aefac4c1ea8bb55f8d1a4b9ea19f376d41e10cef20979139c003dc753d05c7b3dcc7516822bcee93fdbdd35c5b01bcdd4f5007e684c7}
\pessHexLine{87b5b7d0e19c1becaa6bd90240daf434f26d2b1ae6d40b1816db467447204ec03efc1eb6eadda6fdf687abffe4ea281dfe83350035dde44235477dc74e64b1e1f1136b9b926f37bc273916f8c33d1f9ad8a578e7fe68cf1956c8421df2fa4108e7b72c2918753592611d6c3519a7fcad3ac9e26d83dd1073ce539e2f6fc32557e4c03a75e1e64d0534b0e2d1fe5ee3a6d662608a4e99b7faf4f1a3eb80da8ebb}
\pessHexLine{94e888a97d03adf637bbf57f72eea8d4a377d16a2f382c7f83e54188789caf1ac3c0791e41ac5462341895265d8b92658693ad75ba466f5baaec4c14e62d517592cce783459eadf5c1bccee6722e3ba9d3925a4363d091b2781f664f744d8dad6e3719be0589bdd639c73730414bf2a59e7023963c4b5759a20f39656a88071645255f259dd3893ee9eda654671cea155651ea8e6e4c22075612a9acc8ca2025}
\pessHexLine{2629ef7260a8b017a3342c299c7a8cde1b2cfa23c2ba87a5a7431b1383a03b65ec0bee248e5d367a1c7a2a057bc301972aa2a819f95d1e8eab1ec0089a4f5baeb1f1387c5c3412c218f76abf673eaeb728753e8cca50d6b14359c7d601d3858bdece0c2e78637b1d3e755123372ae01b032fad9e52ae3874b177c583f1316ccebce7443192c5f891ca59f4197988b10fce4055416cc1335d779e57a3b07549bf}
\pessHexLine{4f2c6e4050a80e944460332c42ce04f0092618b34f32c8d9aed3ec556ad06a63a99cc057aca3aeae07033d1fa2be39e1d16b4a2e6496cd4542aab6c728ac172cac8943ea736af673134e988843da9f43cfe450636c945c7235f9fe87ea6e4e50a3f14953f59d901f19016a70382ff4c35283bcde4ee5f0403125f08e32599c20d5915a62da36437c0ae31cad334663b6f8a6bb406706ab5bbe05ddda08d00644}
\pessHexLine{842531fc8702f0372bca5cbef9a07487fe1d82db436dcb52b99e3e597648f11900a42dc9099e3c3444073e5582f13eeeb2337b005d8601ef344f0cd1c464b31f965b6a69ab633dbb07a9f1ca48fd8e4ac73aa8aecdfdd46b9bce5eecc0c5a1ad591afa87252879d78a970233c3997fa9fa6d6339877cf7d03ab475623d24e2bd7783e9fb7673a47e03c992974ed64012d3bac94ea340989421f6f760b795dd0b}
\pessHexLine{4d895a180475e9d2dd89d4cd8b2a01d52e36008d0b41a8b631c19ca9adab8e0ffcef120cffd105ac6fc557028341f71c53ce12b662a587646ecffe34f2366a9af2e566d85a79ffedbfea468087472d0da3ae0d8d34e4fe37ffe6a92e433a36da13c47a27a702f1f6c518f5c871fec416846bc4514b2f287208ac50a48d45ca11e1dde0fe37ffae003355c73ed2298216f025685f8ca86b3c6e012b80e64ac78b}
\pessHexLine{a1bb1e55b7e9a2334da3b2caa3e4238f4f7d5dfb5410f6e7e44cb2e5897a0149da570d8a41e07a7f30d6195ac4822d2291ab8091cde4a1bfe40bbd0b834182944672eb1888872e60208aa07c95d914aa94f56b39f5c8bb1fecfac40dc8c5613320771071be48243ffb56cc51dce8a99a0bfa979175381f6f2c35f6df7f26cdc93fab565af3cf84b29cdae6498bb558a8af5c81981b10c0d8464c00e0ad1f61c3}
\pessHexLine{142f77c854bf5ca35dbc87c411acf62a445fec7d61dee2af74176443458ba5f6da16f4d80e04b8e8fc7ee67ba8eda01384c0f6c0cfe914ce38a6c6498e7e0058fa169b98c92a9ccc8a0f867e1282c64b689ec94108c834c9147b85dcf2b21def8b4e5a6e7252c76ea996b2fd844525f889fffd0f6907e4522cbd92c7da56bda3e52dcdcea7fd86e3445caffd115787b6d77b7ae7a4235651051f8c996bafd023}
\pessHexLine{ca95c35c15b7fb83a0f6e6bb44108c581f7bac70ec4ceed551fe09246375c229b3f9fdfc2013edd2b7eef7bf7a914d51529f92f589d5498a5ef72545bd9be9cb8d0c0bdb391209dcaa041e26eefeb4aab9dea1e9d52151bf33b73e036946d53598fc30b94063bd37cc09ea2dfe21e40635de3f4030fbf5d595894e331cbcf559f889354855ec7a2d988280434979b89d9f74205c2f7eedad0424de52c0e1c9ff}
\pessHexLine{73a7ac5c87b2a61cad2adf9471e94cab801d168b5baa5763aba964bb2f840cdd5cab2fc37afde80ceb5179505f66f5a882f68332aa47f85ff3e8235231ef6ad6f91b5f08c8cf7b52b2ee300373a311fbcb10c3795da03e2481eb20897238dae883f23853896ef9a3c07bf9a2e3fae422e894909d0e0e061cf6d2f7ff25ff0f504b0304140000000800000021001a37b10947070000a31700002c000000757073}
\pessHexLine{747265616d2f504553532f5175616e74756d466f75726965724d6561737572656d656e742e6c65616ed558cd6edb4610bef329a6e8457229a6c9d1418a3a818d02a91227762f31546245aec445c825b5bb94a504018aa208da5b5ba0e8a940d157e99bf8493afbc35f51b6823687ea60c9cbddf9f966e69b5966795ca6d4f38a729eb2085856e442c1f9e9c545f0a2245c95d98bb3cb5b9e7e4562921111f7b6}
\pessHexLine{4c894a52360f4e3849b792c9e0a2a01123e959c923c5722e834bc19639cf33aa048b82c779c963e9795f5ed14d914b3a03274f52b3dff3ee4d3ef13e85b3bc148c0ac82891a5a019e50ae65b2812222950a95846f476c8174020d3be110132610be579cf79bad5abf6685ccbca4b55940a98044e698c0f50a04a2844799a32a9a54992152915015c26d423912a498a4fb912b803f73b3d13a307f2820a6bc402}
\pessHexLine{1fe7d7562001b48d4e045d32a950a946158d06c2816e5024646ca3d02c48c935306e0c584d2a13e7446388ead148b2ce592c416e39ee91ec0de34b0fa5303e295212512062ce9420623b31769552eb0ac0220cb915bd609c296a719b34b879afa9e034f5d1acd8ec9b338e927ab6474c442553b80bed4555d16bf451d282a0df34dd06dee49ee7719251596883dae9e21c9a36e1f33c040c218ef02b86c76cf9}
\pessHexLine{dce0970b691fb883271801b6609145d62d9e6e222ae5e98646657bf95c585b5a4b1a6e6f4d0423f394c2db154ce1186e7ef8ed1d5c3da3afa8c86135ab7f4e673add26708241ce30358c240c79954fe83297a959f5e19aa904c15f532169fb890efa84048058c4746173104604d5be9ae631acc6305ae33f17289dc2c8ad8d7756e0f8112c4a0e1b78f405ac61b481cf808c11b48ca9b6ed8c7b18af1c31b5aa}
\pessHexLine{c2caa443543ae3260477d8df04d66378840a51fd7ceb81b6816e146cf0a7c41a872bb30f81ea6acd889407a9b41b3bcacc52a3b1e4583fb15db5150c408a026bf88c71b52d6820cb2ca4ab92212ca7fa2b2071fc922d13a5110284040bd4582c166963a8030633223c342823d1da718c02a125a5e385403ff4c640aaf8248e9f24982e28ff08c418ffb40ead716be56942d61412f4c6c90618ddfcf80b86bc52}
\pessHexLine{eaefca9c602668a95a6c9d1688a213b0df860f94bca9ad0488481a39f921fa798024143541bbf6c8d39f0f8aa8fd3471b51f9d8f2db3c29e06710d57285f521564651aa28ad9ae76fd542b47565f0a932f3d6d90340a6dbc28badef510951b9831161588d616109aa4db0625d4078753909122443fd1f1100d6c8c73874cb9e5ba775d35f9e3d08eb1e48c0f3e48ed9c15e1db7af14d4e69794692a1b46f385b}
\pessHexLine{e42233840e35a1b71b95ed7cfdded66636c3693ce78e1c35a16a86d3225de11c406cf0f7ef3671a61a234b308004e3584e05f71145fdfd205823f5d6e537867b307a49491ac8959e330c8d7f3f76846d5b73bfab551d7e4ed177ea060084c4f8da41628f6b46e0732b649820b69585d3410aaffcd3eeb599432faafaa87edaa0a861f041a1f4adf50e878fca13dba6316e02334ea22b6868770aa16c49b9b1fb}
\pessHexLine{369f9e5a391d7eebf982e85a076eb5db1b249d91ea06cf96c460008d97b734b5560874091f120663533b746bd83ada6a6cf72bc61d602f85f66e6dc63566de7cf757d52ffbdeedef96b67c5bb6f84da07d38b0ac4d253764a6e92a66eb595747eba19370ce0223642f4fccbc3b88d052a08244d5cd4ae3311045f8161e20c4d316059be936c4e40c232215b833a139367a4654a09743cc4f4e971836afd566c2}
\pessHexLine{a166da84a56e7cfd4060c46a12dd67648f975b8dc3f2f374f6d0d16627036dc1d80cdc5f344de6b90213ff45e61dd54e1d58685510fa29f8d40df9ff3aeffe9f5973284d7d841c6acf9e98426f2f51dc250e3e47ef0cbc7a0682cb19f2ab5e879bf7bfeeb6d19de9d364950fd880c7558ef95db2d64f2a68dd6513470e6d80dbe66e65381c28bced052aff9a714a8419c150b00b70c9d9bae944dd76535d5475}
\pessHexLine{93c9395eeba4b91ce26d3f217c49e38736ffea86eb1a182610ea91a6450d317dccc8d25cbdeea6fb3b66f45e1fb0937a6f1e3fdaa9d90a351dce5e07f27bc1f4fb04e1c3eed4792b51b7e51976be8db9fbb7980f2bc766203cedbf7c38d64112d4848fe7fa18150b5ce078938f448e97315cc8a47d47c164fb4dccde3056e20f6ddaf672b813329bdd4d9c2b067d92ebd7339b80e3647bb1825137acba9cfb3b}
\pessHexLine{7a711e77027df3fee736bcc3c6f4a2a937f983a9ebf7945b46b5d8a38e6d6b52abaa42bfe48142e473326729535b887138156c5ed6d3f7504fd2e249cadee0d03e500b86261aa4fd3b21d170dfaf71b165ec02f3912741a3d9c5a2178759f7bd4037063d9cb14761cda0e47015daa59d2baaadac59dd9f221c253ac36f1f24735ee54f9888708cded7766d8768c3679de91948ad5dd8d4ec9dcfdd635b1e2591}
\pessHexLine{df2b67a9ea95888838d49cecdcd2fffbc07b8dbbd5782dc07fe008fbd39ff0b96b54bd466b67ef805398ea3196d1340e8d5d26615bafedccebd226e3f44d849a74665c9788ac26db282d637dd5c223445f53627d85c12e41f793becad53ec6df93cbc3253af04e697818aff86960d0414b6be20e2b72e8f2babfa70ad12cdc80cd7056b7dd3eab603ba53cbeeb05e93f504b030414000000080000002100d543}
\pessHexLine{0cee2c0c0000f12e000022000000757073747265616d2f504553532f5175616e74756d486164616d6172642e6c65616ebd1acb8edcc6f1ceafa820879012977a1ca5ac21d996110172a4585e6085c588e0707a763ae290b37ccc72d63190178c24a73c10e46418f029f98220c8cdf993fd9254f58bdd1c727646b2ac8396d38faaea7a57752f8b599331cf5b35d38ca7c097aba2ace1c593972fa35f34495e37}
\pessHexLine{cb17255b256552f322efadfa34a917199f461f2775127dc2f37ab362d18bb2988dac7b569cf3347a72d1f0352d8f3e4c2a9e7adea333d6ae8a8a4d406dab582ab079778e7ee4fd184e723e2fca25547552335875e4c07403495a37490615cfcf337674d14c790d3f4b66c932296795e77dbe6050b2735ed5ac045e419203224324b8ac646953567c4d30910b690dc51c3e2c8a8ce1aa4b5eb22a82c790f2326d}
\pessHexLine{78eda5455e273cafa0c899c100c58a295af0436c0a11c70c785d59f0598b9f6255c57224ab46aa922c3bba62650153e442056b3c7351425d004d36eac8723482178ac08ccf0560a284167ab8b04eca0d9d008927ccb302f2a2865943a724869de37f78f0b42caa0ad22ca990e9c83189364ba62cab22efe88ee7e5c99255ab24658ef8f5513d0fcf8a0748f1cf0c3ee4e7cfc5d18bb292136af9e325e29d1366}
\pessHexLine{3aee800a797991a7c572d5d4c9346330637358544810830770fdfbdfc28363f03f6349165517a83af7e56870fd9bff7ef71f8f1857946ca976c4d5459394b45141788deb8fe11edca17dc7a81e1ec02241012c708d05d59760bf0e02b5452c57f3b15c82ba95a308e2bc5906064c4a70b6c8fb3a5054dad0703f6b513be365318bd3a4aa6181602a3409d4a06c036792e61078be8e57c56588d027b84223dd3e}
\pessHexLine{2c0a1af1883feabcc78675029f00aee04e0619ad64f97c05fe1a61bd1416452a1f38bf101e52326fd0c2e0f8038de416f87c8e2348570e6b982759c5e008bfeab2411da75f7af4b61a0dac5318dc319e9895b86a80069b42eb7b1de059d746a648196b6b98e2277216b57b0a3f7df881c35cb33714b0234157cc2e62222b84ebaffe56323429f6b466c4f5effe8d90b214bfe85f2c8478cb56ab5be66c92d725}
\pessHexLine{3a1c6b75ac872fb50094724e1eeaa57ba110ac7c3b0c3be48d8c3d518e4288f772c14a86b0ebe219cf59520a972c850ef0050e7f82a247741d17152128b9b1a98ccd6b92ac3ba965ad1695fc7c71f3aa65b28a93d9ec2746de1a798deeb281b519b1f440fedbd2064b112662d4e22aa1a9964d368c277d773cf0256ec07855b172cdaab8c03366c9cac2e69e285d24f93903bdccd6ff26d83607bd4e6fb7b45f}
\pessHexLine{4d85a08372d52ce3294a3e841b0c439dd0368f50b89c1819a5beaa66aabe5048a1ed9e26f21c3768b92f5c98df480fd1a9fd6dd01382a6a0b3b9e06d4da2ef7c621171fd291a44dfe380ff86d51addb4e75abd5d2277998a50d0f7aa14069e51c0f6bc75527261955f9cc22b44fa390ae5d69770a6e403a793eefbd5a0eba6c8ff19590ff8279639bf0aac1ffe29fcef1f34b4af7d93875f43bb21277f023efd}
\pessHexLine{14df6bf0db4d742f840d4648fcbabf65fececec838f41b21d85e62cbe4b60caeed5688580a98849d9744826f90c6c96a853a3f8cdac1ed389f77442e90c6bbcfed203fd4a7edc4eec83552a02d2a1a9bfb7b127790273c903a828d60765172a0afbcc9d951461fd32fe992a48ee0828ad5625ed00be53cb360b7b068bdee4827d136392e8b87f82bc6c60cf8196abf6bbfa7dfb7fdb61d21c456c9dd7b87d8ef}
\pessHexLine{4e08efd77eb7503bb8dfb3fdee46fe43d96fdb2997e2fe9ec4fd50f63b42c9fbb55f8af08ef52e9721f406903cadd9adb4479d4e684bbdd559e8016e61038bcd3e6ea11d700b6dcf2de87cc44473adfdbd986e5546da29e0608b83e830fc0dfea5c02fa8ea1283138309b317e50eae3a02ae10c4863844c7732821b73444c8e9c1840807b78b8e2b9511183a583ed349d2a333917372f49813e1323fd38d1baa}
\pessHexLine{aeff8e49e95f45e284d87e057785e74242c5af1c93c77b3422ca1b24d36ccd3d0fc55b2779da358274a685b57c2e610702b81ef7bbdd41878ce773563e55b01e57e0ebe54445e09291b1faa938620f63fe701c8cbf4d3ba9cc16f51fb394cf28ac3cb9d83a813db7e729ec2d7b9cc45e3e741a8782e1139168451edea7de129aa1d7efd1e38b0c3d940072cba43481712a927903f881f12b72c2a2451427af21}
\pessHexLine{375e8ae7d465a3bc9d1a80f542a0169810b32acf1c68c430ea383d54cec19e8c9b9c5f34525bab264d11265f2020e57987c00d318cea1c1d002f4d95203190970c5da4b2cae38b1056c5654c78276a77b164e7c95066a23a9c5be2788624a043d0c9892344239fb3494f3e1a5a1e50e8b0dcd3eddb70667c84ae98066b9db2c93f5250b05e1aaa96c491fcb4989111bb749e068ed73aed3a5ba72467da13cd8b}
\pessHexLine{6c9649c7249bca273283123f020c5146abd469e28ce5e7f5c2512bfba46afa785f5d921166975ef87d46fa8f3a560a35713439863818e1b0459dad48c4353543be1ffd7008f6d89242325f68ed71824627a05824657b96b5e3427b15dc106a6488e9526d4b45044457d7822ee6c2b13e40b743903090b60fc84e2c3d67392b938c5f514f67dd4933e7992d4c4c1e2a54a2a672e469653a82bd944fd1cad0a248}
\pessHexLine{715ea8a598d45c975e05c1f94e980f064521b2b4b734985477b07ba6e30db22e85eb5f7f2bbb50f2b3bf62fdbe59b907ef48c9c792d92dfec674d97404cfedbb1d7da3a3ae9c58e55ccd2474d15137336a0a996b2873d113c1d19d2d27a2e1c41a86e54efa8cb6cc5f76a67c15f188e9a4bab1d599df3786796e11e0d9cdccb6e77ff81c7d90ae4e0929fe109d7fff9ed615d1f2bf4b73f72c098d39b67ee951}
\pessHexLine{2abc1b41265c7ff3cf295ae1f537ffb2e4976a198fc85b3aaec988a9753ae16c425d0b7b79af86206f79cae2525a84ea119a5a09ac64b693892f829fb02299651f5b1b40703295acbb2b59661848a663cbb657be298e5df5dacea9d583c4dd3217724fc0d6a88c2347b0956c345a3b4aa70f284fb839e080b78634d4265486645d7b6ec595112be8084ab1a63120451fb8a4abb49e5714810c127905675bfec2}
\pessHexLine{55faae174c624efb81669c5b06ec0eaec9ae72bcadab561f99e436f16ebe63e8b2bb10f07ca2fec5544af8b08f30992a5008e4ac324a10ac5b6af4a7e2de98975b1e0b8a72c64ae1b70652c4623945373a1b0b2f034145a490e6a7700a67135db4e158c4672caf79bd115358763e20772fda51849c8295c2d95456bcd3a3b1241c39f4fda488069b8a5fc7ef3ba659b15d4674921d3d57a0170c8881b5f45e41}
\pessHexLine{3f5608a5932499ce7959d5e69d4222a3d202d51077e6743c0420c44882a3f8f554001b2fb6e0fa8fbfa32282aec55fdbc5e250bb51841df4d57743b06ec83bafedb6186353c2f59b8766f66533958f376a8c9a2ce34bca65f7eaf8b5e6b7e9e344e82f7b1e46b41ada8857cfba194db670092d5cffe95bd1beb2cb18992f5081f591e809cd79fef9652147ab0d759b3ad662508eea32c92b4f07099ed38b0d24}
\pessHexLine{486e1093625802f3d5a59529d11ecaea2cb07b44067eacdd49577a58b8bbc42022a77f8c927bd712447a1b83430698107aa70a6d9ec85241ea301d56bcfba9d11937a897f6a31bf9ec04fdd112dd0bd1f610a501cba42e790b0c65a23cd588232a99348d030a0eb2ff53a1e3d4581b6dbebf3ab0eb3ed47467d0926b61524336c148db7d57d77d04c4617df76e018932517146c294098ffc3f04a63ae1ddccc4}
\pessHexLine{8aed0d59e6be4d7b41f900e907b6eddf1fed3b7afe63b41fdaf57fc7a6bf12febe941dd4f27ff78eff16296ff7bec1bffec35f6013aaeefcc920070c0a4c2115dd3798dad08b88de4304d3ad1fc219b8c3dd711f74c9ae44a62f1cecb6ff8eb3b494050f12df0643c4eda30fc4e2a17b882e729ae711ac47ae7331b29177221ba78d2a1cac32f0efcbcd5ad9d6abfebd8176e94c5c1c6cba3b8331519bbb83ed}
\pessHexLine{f0a00a6bd3b3b462a619b3321d255d4d8113d2ad04d4cafb83ad677918c33189b2315925cf71efd5a12883f43af3aeb1f756b1c2396b9779ac28487641de0f7a95d540c8b783beaacffb71df4946c20e393dfa11c90a1614bce66bccd683ede6f2ae378d3f4fea881e3ff67e1573fca4a743a1285732d646c59cd0d23a95473cc6331c75cd98ee0969a80586a241dae8a96dc66b4ac175068c8950c39c168cab}
\pessHexLine{185b1995e0494f797255ccdd9557084667baf2b7cb700f17f215ce0d65713a8153c9aca593b1bef2d020de5026680c65905637536c85971c6938384d214ba4e23d536fecfaab3fe30942d7603037f825bd7a5ab3885dc47c3e9f784ef0b1f6bb9c0e5da7836af126dcaef3c2d1369a7cb4669be344de2b0e3e63fe3f504b030414000000080000002100f647a6a5960700006819000025000000757073747265}
\pessHexLine{616d2f504553532f5175616e74756d4c6f616465724572726f722e6c65616ee5584b6fe4c611bef3575490cb503b336b6d1e4016d82076b00602ace14dd68705049968923d33444836d524e721af01671118ce2d0f2039e5969f6020f7e4ee1fa15f92afaaf99c97e440a7448220767775bdbeaaeaeace4c5ca7daf38a3a4c938892ac30b6a2d72fdfbc99ffba567955676f2a55e94f746593c8f37e71a5b785}
\pessHexLine{29f535351b4a1d5589c93defe9ec07de0f09c461aa29352a4ef2259905e575a6b155a5e98ef45aa535b8c5f4b1a96da22d45462f164994e8bc2a3defd39caa95a628858498e2a4fc2d73b0e0559758b15ad34dad6ca56de9084d56a43ac366657754f29a9e59632a4f6121a9ea585352d2aba428a35552ddcee9b315c6cb64ad4b523999425b55194ba1a9f3984c23dee491d595f6f0515993a6d0a5da9859b8}
\pessHexLine{9be19fd8a6ed94a9950d93cab26c56215f326592177555b2244dbaac920cf67a105ae7c9c2d80ceb22046e09613fcc4bf2586fa9642fb35231a9b434a40a188089ca087992af61b49e7bb3a79e97ab4c97858af408a757a2d74b6b8df53c58965319e15f4c1f25cb4f1b434bb7f061eb9d570d4e0d0b99071c8a216d275f5b5d283b9a1a85c4d3d94c8c4d955dc2a20e6fc0981405731720e18a34653377b072}
\pessHexLine{a376b4b02613db06b85109fa1a9c926a3727d88a75637546f853498ec560a983954a17818443d085c317b7f49cee7efffe4b9aace4f3abbfdee28feefef00ffa113da51ffbf4dc23fc5c62f04ca63b9e840d2f28dc617da5d69a56b7e50d58fc52a26b3bcf01db9b1b10f1a69f61fbe54f3b7a22bba1ab3165a06f02fe0aca9b6b21c9d3246793567425f3b9c9730da9d79d40e6f71badd27979835d48c049b8}
\pessHexLine{a36ed773fa40645fd2ec4029bfe3510c98d8aa153239b5a9ce17268d7b2778033d1da81f020dded7852ef201f8e540a9e6a4457462ba8de606f4250071a97b02bfb44dc623086e1a0cc56b27719cac366e617314e077435c67039437ef84f8195d0857ac098331f44a62e1de705bddf63b360fdbb17948785d3e76646d8ec9da3ca2ac4d2f4b8d1de1f25acced48c2e3249b01093387caef0efc7310c7f7007a}
\pessHexLine{8f55533ab3c4795887f2a9c232c8ea742a1c498666d1a5978ae3ee7b04813f1e6f7cdfb9d11919b396ccca498428f940b2210b0674454fe764b4f9306b13c03f07ce449ce20f200ad9b5c30cf91cfe1b6509cfbca3178db90f83a177b913a321e55e219d0ca2d9e401627c27a6ab8b1dc42bed5082c56c294f1dc16f1fb9631576a8f393a1befe35a98add37f0e407fbd89c2c3cfe61719513534e6c14cbc542}
\pessHexLine{5b9d47cc55fa12bd5511aa2ceaa9b2cdf11893e405ce608d4e60270d499ca0f529712ea3ee86a989c62597b9073def205365c901d11459c4e7da7dd1bfffe6265cfd2c54623f115ae60053d630463e37b4f63bd02667cc15749fec03d804a38f74ed64acf7caefddfbdf41a94eb23fe7e36bd249c7f001f2c5acbffbad9d17b4163638bb6cab844c3e1bc42d1f75f02e9ad42b96d61707b3e03395a3692a1cf8}
\pessHexLine{cb65b275a766abf8fbb1e2cfc68af7d13ed4e0125efa7e867c4f9d479a462bf4a8fa009633def6e9893038b365df4e4408054d16329c53f1cdd405a8046190c46897d1e149b22e52cf5b2331e4def0c55bd8fad9aed0175fd2d5c7495ee193de5e7b5d50f72df9aba3e1ad880bdc5bbafbfacf8320977e95266f39d23f3226f5db58779bc64c4949c4ef4d86c3d8bffbe64fb49d8e9083e4ad3f426f1262e654}
\pessHexLine{2a801ac48ee2a22b83fb5510ca4f2067811b8106e1211bb75ed91acb7e17194d6bc7c6354034ae9c97751614d6c4018fd8fd7ccdd811964b5dc92acc5e5a418570e98007a0e86aeb8d826dc82d843ba7f43a9973b9156ee3ae363d01139c250e1adb38a5a1458d54d5886d8b06c4c184f9a2ac5c56caa8cc633772993046cf9ddd8cfc5ce4f051cf22a68893bfa0b6d691fe55c587080e73dc29b36baaf92242}
\pessHexLine{5dadc6fdcd5d11b940e786baca0bbd23dcaba65c95736987fb3b6164acd5a95c9c4adaf031e36e72b8ee8d0af55e4c4b8a68bec61d0be7efbe6d8a42d323cbd81d5edf7dcbbdb1e2f56fbee2f8447700471f74cfe18822dca76818ab709f910bd89658a43d667231d39fa0c6c1a2cfa5a7cbc60704c7f1f9f4ef230f72b7ec382e9d8f91a4ac5c93a50315f7bb9e716f7bf2a2c3186d1d105bff5caf77bfe2fb}
\pessHexLine{1d25a3b6fd2f1a7ab44b10fc1089531af597bd8b98271a964858078266532647a03e5289934e7cbf76a51a25206b5647c58b7f5c53854e90e9f85fd70b063659ae70e746d83480480a0c5bfb3d5736d3817f7ac56f1cf1e26c50b750dd7dfdc7d612560d665c37abae205f36a371696f779f2cef7b5dc261e1ee2a5e7be56feffa85b6b3c1e31cb982d4bd9cc19535bace977594e2341f3ea509e1b9fa26f1f3}
\pessHexLine{bf50df40b9d65cfd1f5ee47a4d24242e063cd6876f113c3c7d38b0efc0833d04a7c06a3669edf5f1e418f777dac33977a9e9e449588ed2bbd5ad7f658a4fd13cd807a317ab06dab3fea0c2944995acd1317afb55ab55e2c866ffbabf6935cfa7fc189cb44fc6b852813776e384467993974895e9e193f4b43fb665c9395e3a817311de48fb7f88f4c9a2cec1efc5cf692607c611cc072472947659d0d4a7fb72}
\pessHexLine{c195f9d34524c0afcb0310ffeb9fa396d105aa5e760d9d7a004d78840687843cd2e8657300f2c8ea75cf38f43c8d06f1d48bfc7f00504b0304140000000800000021006ad1c1266c0a0000602500002b000000757073747265616d2f504553532f5175616e74756d4d65617375726564436f6c6c6973696f6e2e6c65616eb55a4b6f1cc711becfafa820971963b9a284580868d388499380004ba64005114cac}
\pessHexLine{07cd99de9d96e7b53d33cb5d3939c530e45b1ec831700e0192fc82dcf307f21ff84b52d5ddf37e70d7722448b33bdd5d5df5d5bb7ba3c42f426e5969711b0a0f4494263287ab8bebebf9cb82c579115d052ce3674911fbd9c4ac172c171bfe9cb3ac903ce2713e31f73a29a4c7cf85f40a3135efd7b1582612a7871b2e2deb57377c9b26195f805992712f17496c598f8e7e66fd1cce93301419be808c456928}
\pessHexLine{e2151419fd9fc4e10e22cd9a0fb72266727724f94a64399790927cc0b35c444c937b157060f256e49226aee112f9153813bfc719710422861c27099fb350ef86c32203c9d39079b4c9cef2923897c8127e8b08646608846a976c06ccb002b833aff9a976c119b16f8938e72b7c2d490328cd1c2eb6cccbe14ee431cf32d8b050f88a24ee9e331167f096cb045299dcb25b118a7c07c9124921253597a6153246}
\pessHexLine{b65226e41c3e052f9112a184cc63218715ea310396438888e5f0f8d1930f9f4256781eeeb62c42948bc4cd11a23ce7519a677320c04a592a8c9079588a58e4fc2845f25a333c54c68133ad15cb719f806d3861292424773178da2890475caaa64282ba5e69cce6d6d123cb8a59c4b314616e198b313dbfb202cb4a528eb6e0e1c38733b1fa22e592e589ccf48059f72999ca52781a42f3f2624bd25e6cb95734}
\pessHexLine{5f5f31dfe77ef5ba45a7e12670cd99f482def28ab5730d38e98f8cf7087530680a3e7e8bb545174be451101e082e14da33204b918c441bacad0311f2f95211faac5a6eafe104eebffd8ba31f70720a9972c2c69427f001ace12b78e258682a59ce6244b845c68df997645a4d6a2fccabf67e6b1c3ab5a0bb4949c0b52c54798281a2b3c1adc6afdee0c6d05f2fe004e901545cc2fdf77fef48b986fb77ffe8bd}
\pessHexLine{fb187e51ad41b9d133415b5d300043c541030d14038313839b16e519dc7ff707888ad0655996780b136b8231d1d2e48e4b37bf6bc1a744ea327c8a8c7e0543b1722e629f6fcf44de6250436d4f2f706b5b729d79b68b22cbda3029d82dbafc3786a3df35f1fee635be7cb54bf907f8fa12c3107e84d70b6db0e4f1451ca30d6248798bfeb50cd96a454fc9d7058fbd1da005519058aa984611d5cb0bb454d6f2}
\pessHexLine{372ff1b9b2d9388929b014b962882cb8a274ad08d9fffd3df2f31a51ff137cf93cf1c9c6ec3378539ba299570e2a549605864538fd04247eb053e5bfd73a5e6ba000c99e39a0472e510878a39462a71482b6cf083fb047ac64edcc1f839c61d02bb8532bbecdb9bb9449e492a00fca604bfc54f1aff8e8a040dce27c14498d42157d30f330a9309d731577b8993066195aa4c63ab075d433d90ec9d0b72b992c}
\pessHexLine{45481b3b88534df378064b1666bc059d3dc04d4bdfe784c21ba7c75a73c1d73c6f906fcc3d582395bbcb3bb89900c16df1e81afcb205ad5c86a37a8dd0f1dd10f5ab447fc83c951cb404ec419d3a14d08cb011935f73ff394d6ea27b800db765a74885d99fcb8cbfbc7ca51827e1b82a24922247b7eb483305afab43c0176a1ddc71b10a3020919537fd3c560561596d518c2b93fb0c6e39662f6eea0d0cc592}
\pessHexLine{adcadcd58f0371b3b2f47fa3b6037bd373f8aefb20ee7fd54160ac449dfb9cdcb2a2b97fc8756003b2368c21165d5dc264fbb0aad43e28e7865c1d3a7c3e27e5f6122e4d2d955ec4cb24f4074956e94c55c5372349caa433ab11621e80af96f76018fb3a973c137ec14b81877d6b3068d65ab7efdffd11fdeffedd3bc0ec95f17c8ea5e90a9580a81458333dcbb98e38e72c45f7998d2b61cc61a5038f60905a}
\pessHexLine{6d1a2d495c9434e6ab8304526c1dab6aa78d8ae2a2a7f2d61ca36b9762c0948d523060698af6e08b8d61125ffde7df264418fcb222aa24a0c4eae25f4cad6d33301370ccd124b06513b835f62163a8105d8c3c49cc1f404683a1148b317e080e1545e171a7d0fb1c09d8c7da381c2c080775a6d7345ca73be5a3a628ef0f7819981be022fab3e677f48a68d1a4d9861aa7d02846514f01e36a2bc1c62b89a828}
\pessHexLine{bbd64ddb9e3963c42f2a28e94f6d24a82f7a244ba370572a2db808f63c2c6b8f9ef5e02a7c68eb79a3ad672aa91a476b08a734db93b0b41e324893ba14216585f40ef5aa7871b113773d6a6b83cf9da1c0a37bf9ba897cc820df33dc187d5e6ca8b11b89ebb6c86a76a80c1b0947188c0cec0785246f5f515bbe2796d0660b54911f0fc7288e951c1c3b98c97af8aa195331acbfa409da210ea76381a03cdc8f}
\pessHexLine{b028da904ca7aa9254a2d585e88fd1b4feb357229f4a370d5a237aaec1b6de93dd7df1785fb12a8ef7914e07697461ac347adc7dfcd127ca1c9a56410a3f28dc567ed2353c37a4ea682f376905dc8ac055e3484e49ffc81c634c7bc5ff318769d2692228fc747a154c2c253faa1399ec09ba41aaa1c9c3da160389d531ad9f2442ea40dda6e9062c5ceac431781445d2554065b4fd403a6bbe9f742ea795fa0c}
\pessHexLine{f02ac10d9be782ce6183ac62c0a78d26d22f7258e65f552ee01469a23c9ab622e6578d1f7eac8f806e5e60028d52b4ccd70bb8f98c7bc2a7f717ebd6910f0226b0712bcfd28fcaa3ef342c32a0b32dd3fcad750b00993a0855c7c9eaac78a4c5d32de8151372bf8a7f0b3b1a6ee5df89a210fb8db4a6ad220552a81dbdbbfd9e657acd45a346ef89a25850538d3beb1aaa5752e388a00b03642e90958ee87cb1}
\pessHexLine{e466b09570758d63a73dee5d333621a7be0fd8534c9dff03fc3c2ee3fdf77fa3407e825fe8e34e1dc8e2e81613073e6a106e77aeba1f61106c2a4c822174f8daa5fb8c2e3cda1fdee25603aac5dd8e1b756b63339db5925bba2881fb1ffe196c6710ecf0df7677ffc3bf684dda85a7226a161be7d9e8e56aed5cdd7a202175b08a848cff056f674a8324c062420f2a88ec5b7d21c7f4c08d47f55027ff69afe8}
\pessHexLine{d01b40d2e9d666dd3d9ba9b6934a4d5cb4cdeb22167412a2bfa13da178f9f8787554e22c06b6205055f73389e9c14de55ed0b61b4c626a68ef81c66c4a17fd26ab9766cc68cb0b6a7bb409129c488f3a2b847c99b7624303155271e3747530ba98a6dad1068ebea8f751bd56bf2d1b6bea898ace21e7e5dd21664175774bd7a7a64bd5f727dddb58a0ab28ce7c758709eba39797af541229f55ede46ba654eaa}
\pessHexLine{1b1ad7249d69fd9bb0b6a6db0eba2c32371d738f499f82bb1dd0cc631c392be75ed29b8be6f1b8392cef1ea12356b94843e1e98a4fdb4e45e6ec12c99ca9777424f6630856d6fbb82c0cb17efaf069656e7b1874a7cc2c33fa498be62f15c53dab5a53659992cf35149b8de66425393ef8a43e59501ba1d2f00dd8cfe81adeb0658073b1cc253f48c58a277190a81b0c5ae000ea933488f013c52795e4d50f04}
\pessHexLine{daa23f7eba47890e10d239b7c803b819691b687eb30f19e9c2759156f2f24080d18c6389191dd0d23edca6974257c1e127481f607ab60025454e7b5cdd21766ada6ff5c50fd6c7d5f614fdcd71f55992847335810a03ea45e91ef6cf0855e1712cb667eac70faa74ae96eb78ba672555ad9a3cf9dcea027e6474a747c74b32c748aa7ae986a0469f58479f98ce70d2fd3b79a384aa3cda6f603ca39e47f81568}
\pessHexLine{f8ac2eac51211d06d24e1d544668b5a38decb9e6c7275cf9589f2b12c119525f5355b582e2da79c6b318723599a316077569546c98664c9a664cb991dca7172bd9b52c1efb0ffc08e57f504b030414000000080000002100174f99048e060000b61300002a000000757073747265616d2f504553532f5175616e74756d4d6561737572656d656e744572726f722e6c65616ead58cd6e234510becf5314e26223}
\pessHexLine{db0b390259b1bb72c44a9bfd4916216de41db567da9e8699ee7177cfc4131689035ac10d908017e01db8c39be449a8fe993f7b12271252a4d8d55dff555f553b137191d220c88b65ca2260592ea48697f3f3f3d9ab82705d64cf8966253da54415926694eb5bee3eca7329b62c239aceb7342a3413fc96eb5e68fc44a42953e66ef0c505dde642d105783645232b257830fd20f810ce3559b294e90ac40a7442}
\pessHexLine{8144ba2029706b259c8842322a21eb981b9c51a52543317c0d5a58ae92a42c86554ad66b1a432ee98a6d8129201009ae25b13a67f0288e2d13725c512902cd320a92ae99d2a884f018a873d35ff256e40951748a5a4d245010444c4605d356030f981219d5b29ac113c115dd1468655a012da9ac20a69188d126fcc635a4180ae4d19009a5415fb2885a458ce7850e94c640039552c80992a2b4b0e69234859c}
\pessHexLine{38d38d8d2bc2521a4f8db79011a566c1f4411070925195131438901213b8b9911b0422a71c5484ff6278ccd62f722a891652b9833af1599eb2158b9cbb9ef852d29cc81ee9dc587c4a4d3a9a5b68298ddb72e98a9d6f23aa54735693bf2431c9888c1ba9095be9273ec6b5589383c7a2e0b10a82924846962985ef3670069fc2f58fbf7f0f17cfe91b4c2a6c16cdc7b305c645f04864185ecb10d315e6d85604}
\pessHexLine{8c928d61dec0f5cf7fc1d91846257eb31ec1e8847194fcef9ff05888743c6e0fde9c8a183648380e0056050709c70fa184912bbaa73ca65b308231855a16741c0498608129a8f5862667f754ee586ac30d6b39b69cf600598f6159a141f2122eaedfff82c583c5a7e8ab93d756db028fe8d6fa2c0a8db1b0d430a5a12d22276f86c2396ac14c7c4be3537fc12ac86d4e4fccdd72c0212e64763f87d01e80eb1f}
\pessHexLine{fe28110d84dcf50c0fac94f6426948b59309c19e4cccd75e442d6f27068ed51a17aacd04f6690bd38909b2f094712c299dc0853dc29ae1748d2e0c9a379ec0d0ad72bcd80f8d2a96fb9129e0606cba1af1fed4e4fbb84735c49e5d262072951a649dc26b04956f0443c871a0824885a5cf3836fdb21a005adaf42422b79e0122ca7ee33881a3cc755c3fc5be2ff63ac578663f8d8ee02d6463df39b2e075838f}
\pessHexLine{6e1a4cb3c6a8fa6a863a19679a91f4b581eeac578efec4f7d7212bddad5d6918e49d965238e8e0c21027d0b93d014c9cae723a534516e2988c43f36d0224cfd32a649a2ef62db3d5d01ad6ab83d6345b007dc3da12e8d30d79c785c6700427ac0fd86afcbcacc28898d19368d4b8d5b32314f5317cfed943ef5fcfb344776cb749bf574c5d990c47b3e02b91c64e68a757b1d096a6384397728ab1fe0a2d2238}
\pessHexLine{542d5221b82a2a4b1a4f7a59de33f36e0186dac236ac35c5101afb6fb3ba9352072d032edc87dc42744672e7477d0742c466f10c3f1239df14ac8410c25dcf1d061f4a500772db2c196c3d3e04b637b3be85a37d7643ac45b880edc2f1eef7b6ce167740e4d684dbd0b84642b2541628d3dd7d0c61d1061d0f0802b0e49e8e386830324f2a854b506ab63997275f04cdd26891b2ce84973d3722c23db0347315}
\pessHexLine{bf7858bc7eff9b43fc1b5265e3d61508a353135187a2608595b6bfea690d23b38e6c2bb38fd8e3916347d2ec084576fbb29f5d8a061c56652dc2a9fdd3af50d57e7850c7ae5cf57556631340ee11c123bcdfe6bb106f57eb177627411dc84553451199dadaf1bdd7b36f7f279cf9f3af295b27da321a600b4de52d31ccd851d9a2a945846e45b5456e6c327f60811b7a477c2ded487580ac71a3ac20a986c4d0}
\pessHexLine{4da8703fc741d946c089fde76f6b49fdd9899190e01fa73ea60e839fe32ca9b2ccd077598db6c4527d38dab4078d2d43d368c0d35bfdec79d9e86ab47443790739b8096feb112a38debeb03538813b8ffc50daad0551d3564a4d6dc1d48f01d3e973fbe0f24fc54e873f63b98a12a6afe0d2000a9a893b1137cf2f611a1db1d60008be20af90cbbec4dcd2a46e6e6efb46bb53730f8e209bdd5152d423b3b0ab}
\pessHexLine{e127783d296b5a59d31c14bc3bd0a066701deae17746a42fb923f8a80be96e107681dfa47b1fd0260320b7e8ede49de7838fd21d61a9e841940b11eeaaf292f8b271c3613c4ced2c13cd2a30e9ccc666d77743367125f3d43eb269fdcbc1d4ff72e0f76ab30e333709b0087159762565ddead586bfbf531dbb6bffc16a713edffa3af87f8ba6f7b0c1f84f7d71dc87ad1cdbb23a5c506d890cb452366cd08e26}
\pessHexLine{17a0d1deb3afa81faf89e1d93f6f1eb749d92d94ce236db73c9ac77091da5730fe132bbf632061a51bd3dce6d579a7b902753b49810f9e20a03cbefd4799ff00504b0304140000000800000021002c5964fab80300009b0900002b000000757073747265616d2f504553532f5175616e74756d4e61746976654d6561737572656d656e742e6c65616ead554d8fe43410bdfb5714e2d28dfa03ed11a9a56556b3}
\pessHexLine{e2c02cbbea01a41dcdb6dc4965628d3f12db497783b821b41c41429cb8f11fb8c33f995f42d94efa63ba6766913825b15d55ef3dbfaa2893371219ab9aa51419085519ebe1f5f97c3e79d370ed1bf58a7bd1e2bc14857fe4d4eb923b3c338dce1d63cfaf705d1987d7d00538ccbc309ab1e9f823f631a494b0149adb0dbc348d15684121778d4585da83d0e04b049ef9864b308daf1a0f92af18bba4e51c3393}
\pessHexLine{630e2b1437a577c06d582b84a6b55c582a26375058a300d79835a134982266cc8cce2c7a645ff09c2b6ef329ad786ba4c47cec02c9a98ee8c66f5e5e82a9d0f2182e85f313a0e2c202d6044af80dac842f435656596c85691c95e59acbcd770484e0088f500561e016ad46098adfa28b38f6c92e836cc0998d14e2121d31b49b500bb7e331026d3c7052b4e2040d4345e71a15993b6fc5321e9bb0f19431cd15}
\pessHexLine{ba8a6778e2422f760018239e1a5c468f1ccec4cd5791b6b12e6d74719fab4a8a426449906eb197b1ff8e3e79216cd6080fa7bcd1722bf852227c5fc36770f7e36f3fc0d52b7c8bd6407d1d0c32866f48dd3c093746e7854a155722f7652f0546155109ef0973ba3250c1ccdc8e799e8b1872430ab90990169aeedd287251ac4d66d949daa31da80468488f2f494b18f4f86d123be8fa355d6a30ede0ed85c9a1}
\pessHexLine{867f7e87f8367806ef400d87143c6300a28032f0abe1eee73f21ee05c05bd9f69a6a92c047917a28351da77894ae33d0de0663bd39ee33582403b90326c73409d70cea2195981d250f5bcb0d11687461647e144d3b8e5ce017a270c9fe654d6b7fff4527a9593f8cde1667a299e26d211f61d65df08ed8e0bebcc49512c1137cff93fcbd168ee61d5cdd4f3ca22364d8636375d3e9db389cf621b7f436f764c9}
\pessHexLine{de3de49681a5c5ee2b1efc2319e8eefd2fb0e9b73a738d82ad8e7b6a920ad2f119d8e8b22844c8b0de261fc10b4229713dd1c6aa794d859b9d448f884610c320135c5e0a452d062dadac47b0190ea94c74e8a7bb8b3be07ec28f1fa041047fa821152566b387b96fc5be08b03b3f8498832b349aa6e5d541c4e8c1261a1df4c6a29b3ab4fc1488114d79e7ae1fd28466f5537a240906e102ede8941443d22214}
\pessHexLine{a1f77d820bbbba47af27731dae6abf411f441ff1b547e0cf5bfa4f2c4a2e8b7df034f86fb75707773ffd0a67c6c8d3ac12a732043f834fe8f83b7a1e75efa95fcd2494c1fc22108e15fbb97cbeced0b9f3fe022742b7681d861f3799749af2c7b4a91b6c6ca09822f5c9499b254bff8fc2ee69176bb750d21047fae53ffe57fe17504b030414000000080000002100f7df57eba0060000e11200002300000075}
\pessHexLine{7073747265616d2f504553532f5175616e74756d4e61746976655146542e6c65616ecd58cb6e1c4514ddf7575cc4a6c79969632336414638c6864879c7ab58a655d35d335da6bbaaa7aa7b6c476c4011223b40629d4d16f009881d3fc03fcc9770ead1f3f2382f45401676bbabeeebdc731f9d4ae56dc9a3a86e87a5c84854b5d20d3d387cfc3879d832d9b4d5c3a3e3b5d370b05f8e93075a54a211536e12dc}
\pessHexLine{4bee31fb9cdc9653ae0d4f8e54ab05d77759a3c5c5bb2a79c40dd464dc44419295e52ba461ace01554646f28b06aee1a9903a579728bc19dfd2c53ad6c841ccf3d7ba05419459f9ff08b5a197e4a2150c3b346281945db830fa20fe9b8e0c4b2a665259986c99ce97c30660da7a1904c5f92f00e50008d32a1b3563451745c0843432df23127cd5bc30d2144aa85943cefd37ecdb2820f60914bc373bac3991c}
\pessHexLine{2c5ca74c49d3e8d6fb02bb241a43b55653dce517f088a443809c332587199d386fc75c728d9779e70b15cc905491d22c2b396500c924741bfa426095cb34c15f9173803412103e174de13c964a57ac144ff1eec95d95d31760566b5d16d29d5bd6510d1b7cc04d236c1295a48a33d36a5e419f755b8d9268b01d459255dc2074be42569f4c4bd948d55c92c9f02ba75b627cbfb6b1286dfcc11240e131e07eac}
\pessHexLine{993423781a88114542da7cc150adceb94e9b73954afe846b45b1a49b347bf66b0fbfee8557bbf43549bcd8a3d98bdf86971032966ca2b99cbdf81d6e2b99a9aa6e1b360482391f05f47d8dac68ec5e1d019ea0b6b7f6d7ecd9f7b01411c54ade7234bac386bc341407361d84c425bcaa9b4bebd87d973bc0cf4bfff2b66cb8ae356f3cdc37a18de82b510eb96e3ad0287ed80e2d6f60348a902b944345aae263}
\pessHexLine{966605834ae8b0ce7f3377dfa9f9fb3949b8fa0dedb98c27a6c9f7f3fc001214dbab8e06f36880d9f0127205031b8b1d9c3bf90db23bd7ca12e9733a31853adf746b8f62f776f6ec65efca21926550fd7da785d68da699e2a7eea8952355e6f0cdfd85f21a6bda71cf756b8a3463a6f18ea04744de9f62a74fb31f7ea2a02ba9589d4a53b565ca27296865155bdb0b6c97599182fa68100b6ec49acef0bc4205}
\pessHexLine{0ff80a9924d97b88f91167656226686bfefa826320506ff6dd9f7ffd415b9bc3a67810c767c914c5bd8ed716fcd874b0948d00d5b2570191c9a8f1f595ae3235f5ddd0dfb5b0805e128d0f25685978743ca7a4446cdaa6340d2a970e3d627d279502e6f004538f81c2bdfe3a75970cc5b1bdfa08b93b44afb4f8507c059380c81675000438d771d8a2cea4e371e7e9e105c699090d270183ce5adb7c57fdb17c}
\pessHexLine{a09385cb962d681dd5e9822423210f27ad985a1601e303308fe249e7ce49684993538a3bba4c3aa2b8903a799a789eace479b25e90539cc457e47a4e668f82ecbc0c5106185413d7fddd8b6fe9a9f566efb330758e588971ca4b5151ec3d4d24a78f488fca5e10306d96410544f0326067cba898f67d0021e8f469a5f214f64fedb01dd0feca34626ef4f51773a8148018e7029d0fc30e43752c8c6d60a56b9e}
\pessHexLine{0961be5cd7a7f7ebba5c29c5e95ada51e7bf78da6c7eeffbf5a8b5c589c0663ffebc5ecbfdf52ac620713ceb7bbaa565835102a92d9ad2e6da5cef23ce6bcb92506c2895378c61a9abf8d0258cee7533d313f9f08267adc53859523f9d7301b1f28b86f47a3ff0fa5eab29e4dde53b1f3529b3625d81a4f6e86aafbc961e1d978de5f226ecdfa10b6af7f3ba54a043059d9db9e5e3fe264b674b4acf964aca06}
\pessHexLine{cc4849a076e21a94adc1a451f31e8011d5a7c509fe4cc3697f53af38a5d6e0f27a51779e779a13d356b6f3d4218ed892773d10cbe5d78562cb1a3b63e6f4a46f3b98885e91aff79bb325cc3df960d1f026b12d18609c8613c7440a671e24bb0bf85e65ffa1c1a0e39d5171d6e9f22b818f3ef566fc82604e3ff51ddfa7b7db0df00b074ecc7536ace5f844601acbb7fd0a31a446aea52d56f5b0cc9f2b9d8796}
\pessHexLine{2731025aaeed2ade7d5bf805de35baae515826943c9dd83d2ff5d3c85a58de489de7cb1f3d49b852d96dd246934c7c3513f66aa561bcfa129a127feed74db49bc47d69ac5e39507018a31f8fde13b770f63aca5db7ce267c8a823f50187c7ba0cf0dfa1869954956287c89d1ee3c91af5c399c0e1feed5452c93ea3fc6c37af07640ecae82e05181e3dbb4db7b0f9034aac1145a60920ef133ff7f30e5cd20ba}
\pessHexLine{116effbbc97b33df66cf5fd2273681e8455deee44ad6ae29d5fe3a5717e32e50e1e6322bac1d6f63f5db09840897dca7ae16e3a2f11dcfebca851bedf61a1e5338627839b2d9771c1bd00e1ae8ee92806987d6b23d094683380e208e3e98fa2da3b4abbf5f17bd64c1a0d88a6ecffdddf6fec2aa6fb36e918f220efe6dfe7f807f00504b030414000000080000002100f09fca893f0e0000c82e000025000000}
\pessHexLine{757073747265616d2f504553532f5175616e74756d4e617469766553686966742e6c65616eb55adb8edbc619bed753fc455184aab54cec0441bbc116f0619d04f0293e0588b12146e4489a9a07ed90d4ae9c06688320682f7b422f73d38bf6097adfbec93e49bf7f0e144951b2ec246b63572267fef379262b923a95a3d1b29ea62a26952d0b5dd17d512d52350def884a84f75459850f6777f3dea247a74f9e}
\pessHexLine{849fd522afeaecc942cdaadb4ac7b5aa7acbdc8a9be93cbc5de0512ef3aa0c6fa95ce8f53d3195e9691e1789cae7fbf66919de12a50cef89755157c03a051eb750a4e91b20d9b5e90d303cd22a53955ac932bc7ff35978bf4e2bb504e5a252451ede8ce33aab5351c9f06395e4721d3ea9c45c963f12b0c7720e7d485dbe9e7dc3b34c42af97e10dcf2a95860f4415de559732f95c25d5227ca45645157e5ee8}
\pessHexLine{e430aa6f268932f436449645ad6330ed955aca98178c46ef1efd6cf473baa7c0824829170c84e660b0a459a1a95a488a8bbcd2459aca844ab6ab92544ecb05b443b2ac54262ca453112f00370564acc47349d099df5d92c849c4550d2c191bb9d047c56c564aacb0f2a022a7eaa2184d8d95d005b82d437a0a021298bdf94e7509ba0c4d222f726825a5a596337549b0a9e282ce3f326feb1c0b9351ca9606c4}
\pessHexLine{5ad28c8569a10107037bc9d419567807c899cba30b9636535c56ba3602e2cda369a1757101a666bac8cc72c39da148e4096959d53ac7fbe9da126719b2e83ccfa2d2ea7224e65a82850b053c3dd9c6eb983553699197a99129b39b780a4b912d53a9c16f51ccc2d1d1bba3512e32592e452c3bbeffc0e8d04480d1a858ca9cca187f12baa5e60f97507355c05acd8b8d05f98f8fb45c0a6db1fbb7c0ab66ce03}
\pessHexLine{6828c0b408792c45aa5e096f5b4774132c66cbba328f447a3415a52a21b166192512b697a91c62912b09cd6bd8d00a589ccc08cea3d72181e3a5562b9826cb030122730b22b380beba43c7f474bd945fd38b3b32568998a6f2f49cee9c8d083fc1295e0f4420ba33a6203551060b4c9cb131874e43630f63bbfd36de3ecb5585fd8e6f82dc0a0d4d661f73408055cb9442992dab35598061553879392088144b}
\pessHexLine{c0b94357dffd0588edc3c516e4d08a111239a5dbf4508b3895f719bc85fe690e89c1eead50898182074d31831ed3b1233874f27bcd7e4b057921844643a7e7b55a85e53acb20b8509ac8457a3c3e60558c55270ea69a91a6134321a883da72ba4ef04949efd1f109fc05eb16021167f192bfc31be6faa69e5b066635f3c6fa3ea60785ce8c4892e7882f084c7d0187da05623af98ddb7510435e07a1582ed375}
\pessHexLine{645f24d14b8e4bfc2e5e887c2edf409a1610a8b480fb84870c3978ccdcee64e140298fc395c77290ea4e28225141d4d853228f20e0a66b7ae14ccf878686fe097da2d2a9d4d5d61b96ce8486388bcc92b30e1ae1f09c665399b0c7dd532fa517f779a46633fc9990257bfbb1e32052f96f3967ad6468df9e213ab2fb02cf48220877224f2fba1d94ca47a395d08a830605e794c1e8aebefdfb985e3c905f485d}
\pessHexLine{d0f919ace41c4fcfe9ea4fffa41bf425c1ab47899cd97c5697787717c13a30afe81a5d1fb396afbeff17d840662832391757dfffdbc6454e0dcbc5ba3439cc06c57a99b0d996f5143920aeca8f881314877d55d589c924eceef022a43cc4bf2655d85c7d217462a22493e4526bd0e4634b5b36f644069e686675710e5b021d8e66280e5407478161c583302b9c508ee90b78009d8fcd3ed802ea95b48aca3a8e}
\pessHexLine{a36216a5c0cc0bf8257f89c6866f264cb21550b06a40d0fffe613f59b98dc71d318ef975fbaba12e0079abf086c5ed3e000f904cc8bcbaee5f5d77af4223ab08ba5d9c631914e773882168635d8cbdce8da4c34f9b878125dbc9aa095d8a9337ade88216f8666c971e69f02d2f2b3cf8ef7fdcb346160d1ae3b6f2122a6d829e0d78af40405353021da2d92bcbe0d820f9d1605ef7308d5a4456d4f9a0bd0495}
\pessHexLine{57554b414e75461988f115c30a6187d52da4c58ec19898bfd38e6c2ab0244c45fc926d789088fdf632fcc6d90a8c808e3c83acc1063c2cc7988f7363e7433f05fe6bafc3efadd10b217a6b628c1534b2ece00b3cd02e159c19568d4d9bccf0c2039878a99c6d68744fa2b75798a17190986098f28369f4a1d53532b33a4d8f4c9dee9b0c24ea52ead5561b717e94a0a6cf4b53a5720cb6f5ac71a774b8faf4d4}
\pessHexLine{3dac2b14b8918b6c6f258b2ea896387a519a0217d8edf766e1b81ba18cbc5c09d679be5bbc5eb443414ccf52fba1ce67459af4a9b5181ac8d6d20df68415650d721dc5829bb7c514c270217b38629c20afd536980165ab50594c11ddbffbab96491dcb4f2b79e638b42443d88e62fed117f4a295ff7bfdf4dc24fcfbb60de5b63a026295a03ee27f9bace131f822d0bd813b1f9e1cc7f40b08db6ba38947876e}
\pessHexLine{6ff103a3e4ca48244994cbf9649301f0e4ac232f880abee0ed1526ee7a30ae6d38d27967182a0f98d2922724b081b91659c73b0f3547ef88a86a94e9fc6d8b56cc8cd7b996d8f9a827c6d6d713b47fe8be951d22142d0fb5ddbcf1c46d8e5c713ee47db62fda1dbcafbefdc6729d8291a624833fb47ac1704346207de3988d6d83c841de33d117c4815d83ade23df2ed3abe83d495f45d8fdfb4323f040a7715}
\pessHexLine{9b40df69afdf42b4861e27809e6088b79e70edc07f065381ded12fba20e4e03ac18fac8bb49a80b04b7d8b750a86351b8dd9fdad106d843093c248fb66fc6d3c617cd6edb68692c6c469a15585faaadcf53a4d9bccf52977d4c3713c467cfcdb3e897a19d266c855681f3a6c35bb68459cc5642bd99fed5ddd2f5f7acc2f10b3079cd706f05d99f3896de677589937b3fdabac83732d6ce603577ffc33a1bfdd}
\pessHexLine{639abf44b511bb0956275af9d9a599847a08b6339b909917c2b4340f30cb1a7df3b228cd24d6c62def584d97bb19ff9981da0f948195639f9d159dd0169e817274dc2ab02029e452d25df519f8934e5898a0479511fa6866de7d788576993ff5940f7ee02061596711ef91e7ef4cc83dcb6416d5b95a6de7772e3d8c166e1b7a397bc8154fd3f7e6122411c16d3256f0d419ffcb52cd79426b92c88e1c6200df}
\pessHexLine{ded50799ecec4afa9dd1de812839ace8c475bcfcec16c0426176c0dc247a0bd1a6dbd3cd329b559a5a5666aa62520c20a89209e471773e2f3943b6a4c073fb66508e4a6c5aac64c7f00c8828dec9a36d213772e8db124f3e5afc64561eed60d9c2104ddda2b7a91f58728a73e40c65b8a9da76496f13daedb8366c89ef66da3bd3a8cba6a6b783fc8b82da070e1f21c4a6f05b7b38c02707cdf0df4efa4b044c}
\pessHexLine{9974847aced9c409f5b84f34ba6dba8170e244d5492ccd52cec7d747adc1903da4a9ed646e73ead135761f7c4a3327929732aecd8068e6e717c3666e77bba9dfb0a5372ff78653575f7f76f76958cceec3c51ed9de0aaa30558731a6af60a2771177a1a8c1f0e407c5f9caad0a0e8a55e3103ba42ea5db9fca590579ae5a19ce8235039ae63ba7a95dc1f7ac596567284e081e911d6d36150260a9f9e2a7c269}
\pessHexLine{d73bcc2d9c995872b5ffce20caba85b41fb50fc0ed601fac80aab8a77229b4d1758fc612e17f98c8f8cd889cd06398d3274516aac40d9707c866746f4f377d6d6bbe86d6ae065df397c1c0017238c5f278c22c588d0e577a57e5bc3df2d309d38ab62af18ecf02e4eee0ddf5ee3ea18756025e73ae677f062cfb01f38126d6ff8eb297f48c1635aa2c5b665a00cf01e030cc0e9003f59c162b0faa5d023f0327}
\pessHexLine{cf7bf66555d3d26d6b1cb0ed9516561396868ab12d2d379b9d49ec17c99bd45d7c5ed2710b7f68b2783681f49ab30eb786c753153df7b6e66ba487b9a4d49de4fb3a5598034a59219d3423302e8cdcf1fcde1cf1c49ef61f135f39a1e07559c1a505733fa598ddcd291812d096555b2c111fe3f319f07117b993ea89bd7a70bb5578f5fac1f6aea65daa7719ee896906143703fb74a41c4f4d451c6c79a2e7ca}
\pessHexLine{f540f559ebd0b0250a8bce39eb205a5ed19fb57bdbdf9ab1abd670ddac55832324d73b8fede95f7320f7a22d4c675c064f43703497d5698ab21c7e8108eb58d136123627c6bb65b88f9961863accec6664fbf40c6ea2f86a4486c2d35f3c3135f0029591f1a24f442232d4e3e564e3164874a6229c98bace55542865ecd3bd6ef188afbe784b7c43e7f043494f5298425c8fb992a080290718b4ce19769cd1b5}
\pessHexLine{6b83ae70ed9a91e23e4876db53c0bb5bd45ac1df01afef776d36b6bcafc363e333cbfed3ce40de46acedfd9341479f74a0b546f74b7f97099a11e9fad5f6151835540d6fea5ffcb7377bcc792e3cd94ff33b55fb80102c084861bbe7e69b0f972d730cd6dba762462d7dade83af7020b768a16f014ec4789947586472b4637a1f5668cefe03a7dde97a2acb531f9d088d18de257b4a6cb462b1c9076eb9a0395}
\pessHexLine{2d41968342001580b5b68a795267b6f3e41344d77afbbed4f9946da05abab2f7bff0102a13ad06658773999874bae93d370d5e2b8c6ef5a628e8ca3adbd8b681d2ee4201a70fd9d93337b3195ab35e43dbc92abdad4ea886201e64305126e08bd4dec4e0c95213e62703adb432687959d45fd7e9a9f9a735314965843f3ee2461c73db3c7ae03632475c8d0e32661c7573314b7077b12cd2755e648aef2198b5}
\pessHexLine{f68e8177afb2428084251f99e1422b7e9ab99651faf688c1208d5a90fbbdbbec4d3b8c543e7cefbdf740b65b6b2e237c89e6b9a792d6d6dee08403115f9688d4cc5db15b94f6e02a4fb9c7b7a5251f68754f8786ae4c768e881e9a29c506119c6409a948370db5b5c6d537bfe78b4aa20ae3b49883ee0d638e79af57bf86b5cab7252424754181bb44515d14fc3d427d380b5339eea0f8431745c047cb76ec61}
\pessHexLine{10355f7f10b2c69ad99418ec07ac950ff9571b21bebeff6bfedd7ac64ac3ef26cf13bddf52a9dfb15130efb8f141fbd1af5cf741737389a143c73e0369e9b819fdf46faeba21107c4ed8a077b4b9c08a1abce293192b6ad1768baaa844da31f2ad28d3b67577a4bb3be83836d845836cdbce1bf1473b43d47694b3e07bdb022fb00d16235d563e5a663606fb8747d92eb86eb96eb6092a9113b5e67ad1dcbada}
\pessHexLine{75f1f4ff504b030414000000080000002100aa5be3060c060000cb1300002c000000757073747265616d2f504553532f5175616e74756d4e756d65726963426f785363686564756c652e6c65616ecd58df6f1b45107ebfbf62100fd8c571c0543c0482689246aa5ad212f7a951e46ef6c6be8dee6ecfbb77895d84d40784ca23488827548490008977decb7fe2bf846f77cfbf12a7a62d6a6b59f2deedececec}
\pessHexLine{ccf7cdcc3ad37195721415d549aa24a9acd0a6a47b37bbddf69795c8cb2a3ba832364a7665c25e7485e4174e89303b7af45c2935e2f850c46a14459f1ff1a8d0968fa916b42c4ba5f328dadc78277a97f6ab341d531eb61629d94ca4e9068f245b4b56a7676c48e724f095650581135de531c714ab812af1843dee27ca12be65c2d457b92a79a3302c95c53e64b84885e48cf392fadad0c3cb6768fb4def88f3}
\pessHexLine{87ede856498908aaacc898a4365055e6ce1c95976cfa50067362cce4b634952c97a47369b8e448eaac80c1648b54959f902add612a83a5b59d3c625995e2246532c2390447db8784c279f94ca49528b569471b9b519443b32ddcb62ba2b5188a48179c9395f88969470dee166c9c1a1b26768531e35d6d986eb3c939ddd39950397561858295e37b46f715ecd90db63bcdcefab0788f73cb3baa1edc4807daa8}
\pessHexLine{32c9e0b4307fd9abd4903a762e89b9a7f25317f633c6d90ddb44a771338ace8451de035f6534a42d9a7cf3e3d77474c00fd8681a1e3b886cd07d38ab0e7d61b0099cca3994aa7c80176cd99c7170a9367829cc98ce590d92123eb055d626b810b33876e6d0729bc73d1e56ea8c1a31b6dcc789329a7cfb83dbbc490db1f4ee014e4543bc1ee1f59e031cce477193b622c2c78509c6d1a88d116dd34d8fda3a8a}
\pessHexLine{6d6cd6ad328a21d09833a2ed717bd35b10d308aab6e9640c753211f9004e9b3cf99e4e5bb5ce539a3cfe150a4e9b505fcfe089aec1a45a606b6a257458b0106c01a18e729b55294edac34f8bdc1890cc6a9fde48530ad89b8118086ce189fb7d2595e34a0d42ff7ece26cb69e06f2b1a061c52c6c256c613ac55132360ff5c05da60b1068dc724003d85fdb04e09c4c7c7260765b0a0e642cc7d9ab2f10522e4}
\pessHexLine{c3d1489cfce4c963e7a50f69f2dd6ff0303cd7e8066c6194b86198eafac7033c77e953878c7bba0082ddd910e1a0708fd3524c176f91b7e96ee1451a7338d03f3f2d82c38514cb532e49bae8ca4423ff410ce6752971df837a7e8b0e74ce59518ea971e8300b29d956c86f23fca6fabcab1eb187c8e4e91f8fc08aa950b2426ef2f44fa85d9dcb67192ec0d167253fbca40523a46be5b81a9ce049dc48b95fde}
\pessHexLine{ca1125bbd2c4e02e95cbb48af98e3e5f25148c062812957b7735c9fb379ad1736a64cf5685af266f17001aa3f1521ab810f7da8413e18c78f697136fbb9d7e210c3a30ebf779c2c04c9d33165e75dcabe634b9349642b6809de0b5663b6439c869149ed1d865880f66d9e40da18f478ef86b30380befcb61f14241f96fd05c677ef3c5d11b147376c271cf5724be42f7c23156aa981fa097a3c015abc310a008}
\pessHexLine{083a8485347ea0092d53ca66c3793455a8782273eec431481428972395d5297cda5b9446e4167d50d642bd8ca6295a1b21917db59495b150a2515ccb24b42a8e9aefe1a54535f5b9cf2ed5d485a84adfb4bd65a44d5c6731bc5238d9c77428dc75ffd3ae9bcfc6723947092d159c2bd129f9a558dcaf725a6e0d68fbb3e5b6007c767607ce4ea9ddf1d6fddca44dfac84fcf7cb786f46f9adf00159a8bf5fc0e}
\pessHexLine{a7792dfc5ee28feb2470747e4e26b8a215839ea5ee1006bf5a55237af6b76fc844dd912d36dd616b20a62785898fa9b2ae9d4d866155c8a2c97e60f92e2e3cf51da3ee8371a561d73fa12f5359c82bb8f3846b846d5130d8293cd165326dc7665cb72c0c420616dff02d3c974a6e4a65648538496db1976bd484946e63ece26e4d960b810d381d7bf2bb366db6e54e150ff88a62bd9adcc1b12f41f0b0e26d6c}
\pessHexLine{b02e79e3d069bd7acfe082d96dc8a36ff9a8dde6bc33baa0bd579e2b5c075f8fc7fdd28bc75b72363a8f0eae242b2ed6cf5ff68693597de3fa9f024a3ddaf6ae5a70457d937e059deb7aaad5c0e85d8d1cfff7c9eb444e630d06422184babaa8763eee7c78fdbabbe11e88129e1874d6d184dea7ced4bc6bb516a2431669db0edd2de2e2a279f5edce2baa39a7a395de6c9133440a5b86bbf4ec49f7313cc6d2}
\pessHexLine{442003274ed37a0ad401b80471f7cf05b271143166d7fccff32f504b03041400000008000000210045749e19dd0800006519000028000000757073747265616d2f504553532f5175616e74756d4e756d65726963436f6d706163742e6c65616eb5585b8bdcc8157ed7af38212fdda62d5f207970329bb83d1e30385eafc7b0c30e8da896aa5bb5482a4d9534d3bdc94220c16cf2940b214f614358480279cffb}
\pessHexLine{e69fcc2fc977aa4a6ab5bbe7b6667d999154a74e9dcb776e55eaac2d6414d5edbc5029a9b2d6a6a1d7cf8f8fe34f5a51356df9aa2da551e9b128eb429a6b089fe9b21669d311463f3f95ab5a5b39a3b0c7cab451ba8aa207f77f10fd90026351905ca5d25ab2bc53554b5ae8a2d01732a3f99a52cf952e54533922294c9a47d1db5c92d5ad492548e462a15225abc69230d2ed691becd715898ab4c95425cc9a}
\pessHexLine{e6baad327cced45235541be89e3671f4b482043839c54779d6aa7351c80a7c1b232acb6a5a52f8bf5073692c359a1a9c0d995a889e29a71373cf742954057645d14b7bd6424569292d6008d2e7d2f8cd8591225b53291aac8b427d01a91a312f644c2f2aaa856954da16c24ca20ba36191650b6ee0538a352d842a68de36948aaad20d19d9b4068a62a1b0ac7c51280b99e2e8fe8328aa44292d2c28f73935b8}
\pessHexLine{2c8a742d2bb2297e653455cb8f6b6944a38df50b87b2b272aac2c3d362a98d6af2f2a5b8a0d746cfc55ce1c486d9558dd10505b6871bdb5c01917301eda135fdb2a4337a4297bffdcb9774fa4a7e268da6b3d9667d9461f508129474f9ee4f4c37a691d8faf6d92f744667e301cf137a496f40f3765dcb7be00bda068f7432a3d34399aa8cc99e9fe13da2cdea1bacbed2952ceb66ed5e86a46f86321d82f731}
\pessHexLine{70d3903f6914448068a9ce2456fd8720f2376346fe7d7a261c1eb18f91a1171db018b96d95e6a25a7ae88b012e5505441360a9b17719135c0b2069234b2adba2519e6c9d38fcd2880f3fa1cbdffd8646975ffd9a5467a989fb056baaf1780cad894639d332d16a428731b0df4a5ad1013d774179841053d2c473bd3a6e4bca0033305f41c7276efb36d550949ed98123bc967474d56138e600a60087b410d672}
\pessHexLine{b6c0f3a2ade40ac0c7635b215964d7f0068da8eb62cd8a5bd9c429ac9fccd5e7340217289ad0c147c41a81f0dbffc2ce40303ee72b27b5459e4316c1f6d3b0bf9465b25005e27642834f6da5ce27c818ad4c4495cd4834604197bfff876323579cc2d8d4ab716cd76519bbdce24fd93a95d694e3df6a3dd82763557dceb9f35c86957e0b533b4a2317aa9274f9f5bfa43b80d613fa5932c15ea77dc2df126f88}
\pessHexLine{f5e5d7fffe70e5d6bd72e6824e73b9efa8d94009c8e9d07f84ecd502e9aa4a8b364300703e6cabd602f38b422c81fa0cefb64dd9a38bb6a03a1756de9748304897c827a4db06c1e062a0d2954ff62e2233b98021acca5ac9b96934f529052022f7fe71edf66fe2f422974642c80ba99679c3586350688604ce4a733c2293e74e8d5f110e93bcf488ee2360fe4830d2de1a1907193ef55c3966a60eacccc4ea52}
\pessHexLine{92613677dbeb454c204325977d5450c08176cfa9e01ab15766ef04dbce0387b8ac0d8d6e214262db322964c27c9c34e31d453cefdbf00ad2ef688533bc4a0e4c2113c77cb2762e9bfd840cd29e471057feda4814c9ae689242f6249f6d84594282aa9990cd1d85488d462516a8ca675ec4ae2a5f8120d786c8ec69d3700d70c0f18bc8f6680664b6a96bf1eb4e8e97e321dc9c89b6207742fffb2b9d70dae474}
\pessHexLine{385755e6960768f5c6f569e92604d68820dec3ef3bee48458d8640666f610ae9e43f24578fbc160665489728299b3abb5d1a6f590881bcbe047547be9129f738af853209dca1b2db99ce17a2c6c9db574d98c290c5eb1b3cadd6aea0391b86b2850f7b8eddd635b0643e07de42ab75e79ed53a7e840af9777e788c78fee7a6faf1cac1f0f5711f70a1deec3b99b32228aceb08c20b12b57b4fd4c2ba6fce9b94}
\pessHexLine{9f3b11b09a0b4eea92f97ba8c42c26277cca43dde4342d429ebe7cf70750cfa8b5dc273b36609272df25422bbaebdd3d8eeab181d0ab5d27ff418edae39eb9e096eddbfff0e21d0cdd3716a31b60ec8518c721758f7aef1ed0c3de5bbee095a24e42a2f9022689faa40953463b59731365ae3eb2d364b48930bbc9784ec7d1d5d8df0b450b95f1e331640563c462e79a9db4f35d5cd3a7a0efc525bb999193d6}
\pessHexLine{969ad31b3c12e26797534889efb76b5c03e4d98edff48d7e3b0d3972166d67472e305747c176a6743e82d526dc633b1966be043df5c35fd54fb0be1eb9f664429570ad5a2985e55328b4a5fd7c8b56ea4277836de4075a6927aef3f1c81a4c950e4abeefe11d3c466202151cf329263f9ef72adba0ae6dcd04fbc0e41a2ac020cc264798355cc279d13797bc12c052c845f382670ecec02f31ddb90a97b30805}
\pessHexLine{9fea47866242051ebea20d79d8fffd0f2061735a48cc494f68d4b704c1870391e27e26065b46c94eb4e46727783ea39f52d77cf09c80d0c112533dc4cab43bf288bf78e930fea25f9671b8c118dd3c0e8d61946f36bca647e03575df1ed3bdefceb58fd1474ea7bf8de901fde8d163c738b83e9493eba3f83a33727bd2c5b1af5b2c0a7fda33827a9ed2274f4fed0f36bc617fb318247bd679ab07ad6f18f3a9}
\pessHexLine{57116de2b0260e3d96201a96863615f2accb7eef6d72a2f75447dc785d4b313d623e9c3cb804dfa6d7ed31e7e7a5a07c60b2e383894b809dc29cb406d319d681851a513aa1dde678e2dac16eeba4eb23943d46d2e3965b4e9c09a65a17b1bb23e28ccad3dc842edffd19be6e53f9a2919b2c3721fe99880c996fd3a1ce7a4736dc9a6dcaff930e596ad159c623f6f94aa66d10a677ea75c3bebb1dab023bbacb}
\pessHexLine{844492efbe1e32ec1ffd98511fdd9dc5bdfee03e595ed9845c1b27663c18d07c99cad9601f6a9cc124e0effa0e3e1af488012c37bbd9393753e7b3b0d9d71c767e98cf467798e512ff17f1138cd62f7483228bb091d42368016bf8e4748b0b2433b0667fe1e0a273e3b041e0de6ce509e63c8c32bd81f0bb0f74b325a7e5a37debf6a9bfd21dd6d2e0fafc3d00d0a64c86f2647a4147fd4d6890e599360681cd}
\pessHexLine{ac63b40549b8399636d18be40a73e48bf19694462e06d3d01db1dadfcff19ff755dddde1bd6116453470060498ed227188ba6eb92af82a9e67a053065c21594756d5a326e18360f61d7bdde15a61bc4954ce7d834eb290eeaa6134fcce975b61ec36fe361029c10cb3fd8001478d4fe758ef54892289ceed9aebf5ff03504b0304140000000800000021000c481ce5ad0600005c150000270000007570737472}
\pessHexLine{65616d2f504553532f5175616e74756d4e756d657269634c6f616465722e6c65616ed5585b8b1c45147e9f5f71c40767c2ce444d24b831c14db24121899b6cc495b036d5dd3533057d4bf5657b4c023148509f4451419080f8a0ff20efbee747cc2ff13b55ddd3dd73734df2e2c232d5d5a7cee53bd7ea30f6f340f67a49ee06ca231526b1cee860fff070742b0fa556de5e340964ba8ee0762ea22c0fefc499}
\pessHexLine{c8541ced97d2cb79b185762f49745caa5064b221ef7d784f96499cca63aa4ea6d2b36fce0edfe8bd497b34ce8360462a4a33b05138edd358452a9343a155360d658653412c7ca97bbdfd42ea1979719804b2c4af1c8f95a7649491887cfcc31e522969996899621bccdc1949a38f70f1521b7b44d06b988fe8ee54b24c11580e29092d712881be2a83723ace231facb29804f933e143a38956be39d9cba1ac80}
\pessHexLine{56909b819117479e9699c4839672a82b08e924d6fe0e9d402a45e093a6f0814f91f5042bb4c08fa9632dbc408ee8331d47134a41206992cb34857669a6828040ede79ea45a7c9c486b5c3aea0dcff67a9108659a0850b4bd5479fe4685270e45e08e1f9faea8c9278647ac53fba2f62cd056c0d96a566d1e0063a13b5b87b054de9419f8d3c6006a33aedf5e93ecd1385586db9dca45572b2f7782b57eba1aa8}
\pessHexLine{2451d184e3684837102e1aeeabbd5b3bc9ba7387d25c59f78f630d17daf822172e0770366ab49ca8145c4604f07c392611245371cdf2e927b44bf3af7f1a50bfc40a3ab8520fccdeafb47b6959e59109184aa86f98d8ccc06339309c5d99bd3263e6d1e6db43e8c55a866db51da935ecdd20a33fe5a728d6e1e1fd9c03bea4f9b77fd0793a4bef43831ee1ef61bf8d0204194ebf0d6868e550bf10418ea38387}
\pessHexLine{e6f07b7486faef80c3bb35e11738053bdc19f84d4521693a7ff2d546cb2a8dd701d71c7fc2c73b413132d48bc3254dcb057dc6d4c24d9d34771df8799345cb12bbfb8da1ac899fa2fe511ca134dc6bb13b2691b1c0f977bf8328e0e842b637ae69fcfe3a3cd38aa28e63787fd92f175e9b5f96e36eab5b98f8945e596fcd92b8cef6669734bc3679a4c0afa9070f8ec0f3ee2c91671ed1bdeb2acab0a4a36314}
\pessHexLine{c65065ed1d34a8851f51e1331d0781f49d2fa58e1122256aff2e5d89e300ca15589a5248fd23fafb17bb5dfbad394be6547f9c47e4d0a5cbf4f6800aba84ffda2d7823cb8c4a176bed09aefca56b1bc8fcd99fe50eb9f3677fe19d7de5d207172f9341e15e2364874cff9146d1635b2cf79a16d5d266d1a7a0d4a2a544a6a39d4ce3409aa69b6775817545aa52532b2330b3af1850ae6f35ab4f2b364bf8bc78}
\pessHexLine{8ef511cd9ffe60bdb94b0bc2062fa000d3aa3e71fbfadd513cbe899e79c06d5d1728fcfbf7735518481fa02f5f078ac06d19dd17cf0d05c17bc50612e380921d30846226a2f92f90e3ccc129eb0d9cc7212a2e923e69c3eb08df3fbe48add88be484371d4f449e0cf04e96c2cb5642c6882e2a595a4da62f258c05b1c0ff222c1409337a6b116635402c335f9075c3afd2734b10dabf7628dab5918dc70509b5}
\pessHexLine{0d580dd41de3fed15804a974e47d27d339f6e64f7fd492a79d8f99c2521ed58bcf77e8408d180b8c50c1ecd848d73c1b3416a7611eac37d9fb7f9adc624e6c3e1b68edc7b4c36b30c2cf0edd01101fc5e148adc0438f0c937e2b5c42a4589d3998295653bbae0cadcee52eb2b9995e362674f562c46ca9bf5c280c04ad8c5cead510550eaa1e30b089dadfce90a16cf3eb749935ece815756acd61155216f4ed}
\pessHexLine{786def1835e409828c1b84bd0a9d52a3daaad340605b8f1e07b64dec3797a6f6344dad5b9917a759ca2d36c482ce9dc79d447a2ae52ec25aa748b1ea5a8209c0cc01a6632c43b4320cad40647d3de5fdf9378f0939d89a8eac11ad09693b9ef3c73f17b883b2c42eb4c356e1e4fb510b353b691841806900162caf021776af9baeceb424157ca23b6eb10176ec3b321e006d23a41240e7c0f43c1fec77072b43}
\pessHexLine{eab8e632e01860a0d828d3224243430761e60eae960c1c37914e30726df9be0a23c7760cc7ea73bcd08e65d614d63ba70fb7d3055b43d519b02dc6cb8cdaf35e8762ed8503cc2f6cd80736f69e59a86cb6f2bc2475f52a551b5121bea4e15652ee325133817286ddaaeffe9d0f1992cdb4a3187fd3b09f1478164738db0ce42f09646fcc926734a15d05dff3278808c53a5d9b642d11ab09275a13d9932d0928}
\pessHexLine{9a0444880a2a3b813a38758a56ecbc802d68b36cb998ef988d8075ce7c4d692e9a8ca673175e2697abab53b79eb134c0512c5f91aa99d67e81d93745b1ab9063b27739ed3a25485800ff3dc29713f225cbc8002650e5aea27b893334f616e72cd66630ad1ee0a7757ea833b87e79dada3bd87844544cb9e07185b364ac82ad789b9fab6b62e78a2881c9e60f67ff00504b03041400000008000000210078b9c6}
\pessHexLine{e6a9090000be21000028000000757073747265616d2f504553532f5175616e74756d4e756d6572696353616d706c65722e6c65616ecd59db8e1b4919bef753fc888b6defda4e32410136c98a7876465a892c59cd4aa08d4cabdc5db66bd2275775cf011629426815ee0009b8e28e37e14de649f8feaaea934f99d9240b5632b6ababfec3f79fcb691e57891c0c8a6a9ea888545ae4baa41727676793af2a9195}
\pessHexLine{55fa65954aada2b3bcd2913cb0efb914a6d232955979a275ae07835fbc9457456ee48cfc2923a352e5d960706ffca3c18fe95465aa94e342cb4819ac93bc8aa43164445a242a5bd2a52a5794e59439114442b916118bfbf54a527b4e19129489b2d2d8029e1a54ec7a4625369aaa003d19d7f49715fe4e083406c66ac504f2792954864d0b9da7f69888ca0af4b46099f121cae562a1220505496431fe2f1396}
\pessHexLine{225f6a919ac703551ad272913825a932d274e940aa423862f6b8ca2ea43672421eb898f2aa2caa72d01c8446ea4252ca26127a6c566ae138cf5526f4f5f8abd3afe932d7f1848e730d30ca8cb5b3a241d8cc94b0cbc05491551a72cec55c25aabca6459e24f925deb4e5b3a892e41af2d8034a9410a5451ce7f8fc6430be3718642295a610406c9787b0d924ec9e17322313e12da6a95afeaa90503bd7c63df0}
\pessHexLine{879eb18d01a703c42fbee860e497ce4a08f45c9660d02c59a31d2b1d55aaec117d21e258c6275732aaba344eacddb7969f1550ee4aa560d03ceb935b0923a77995c586f67af9bdf198ced45529716e5909cde68127cce5750e4b587c85d2632c12bcdd2ba7e552197c9b10608de5a2e3ccc1943ea59b3ffd7de8dee8d3a7f4a5282749be3ca2e0c123fa9802fe6ed688bf297d420f8643fefb683000af1ca2b5}
\pessHexLine{b4c2a50ccb9596b247f421ddfcf9df1d86536631bfa62a835fc4ed83c794a772299c861c70d10ac19cf5e30ed186c856251cc8544d78b06749b8f73545a260376834b70a6f0b2a19cb705ec54b5976851d105e473fb75afb00ffa226752c0a723bff35e4e70fe81e1dd5df7fdb539015e6c70f8f9cae20ebb5dd45b439896d06998ef20ceabd64d42361cab0c82f47d47ccb17f838222c86f0be19ceac04a276}
\pessHexLine{5550f0aa053de848f66a87b4afe82924ac8523d297f4f2e6bbbf505a25cc6f6617b35ca72142135f109a915d0b71d003d4e5f15697f9d89ee6d7a6286f3bba0b6cec744ea491b7bd5c9ba05b9d56c5ec71abc7e0426825e648a3bf4f69edd0fa039096df489dd37a46418c45d4094ae9e6bbbf393003d15bfbe6791ed37a88e49467519e22835a821c54c2e518f81f5ceabc3586cd2914308dc05580cf1522da}
\pessHexLine{3acb7a48fff9274df33cc1cea75045dad480edbbeae1a49bd539ef061db71bf2bfe0fe08092031724885cd4ea789700805a29b028ff358d239f6bfe208680e0ddbb06eb409538184de57c92db50ab32c53a6d7752b3640b365546b66c98d087ceda7d92e24175aae2b9945d7bb91f436a8012b51a5cb2d68c3b9cba4ebe1e4c12e515b4d1b6e56a03091619ec99d0ab772350a3bb7ab55965756142f9347ee8e}
\pessHexLine{820d27389c9950ae3b4f1da956764e92cf5ca5f775bbe0ea3196a6e40ac30ee1eafb88901eb458824165b8cbb12222c170a940bafcc8d88261ab88cd96dbd6407fa3e24afe5aaae5aa9b2e038d4f8d2d38369d45829b377f0576376fde70dc18594ea0cf52ee49a9c39175cf7ec18b8fd13358bf9e38f5eaf55a881d96d04344ff4e16ada97baa84503593cbfd1addb7d6edabefd8e9cdc4dedbe41379c80170}
\pessHexLine{27bd423474e80acdac71a5585d34627a304d95364b8b2a43ea4352fe0c968a10d3715f353c43020d9aea512f0ff741c2c4db0068eb099b548f7663b11904ae20fd928fddaf73f613da534fbbbdc08e2d8f51e98c025268243f24da7501ec600ce847ddef888a74d665d6471c5bf8291a100457c076038e6ab1b8f9e36b80319ca485ee1752068d610def102a5c093da236d4f8d511111cf1e6dce2dcb9c5eee4}
\pessHexLine{d62492baa687de12acdcae8c6c87a40ea01b7de3bb44be87f1e4825bb9e0390bb2d78c486ebde2e9210894e948e6faef53645d8596779e5f9d011368cc91b09d37ee9c35a25d18b812eba3442de87602919d88b23d2946a222d37dd454afe5960ddcc6439968c7990edaef25725cb42baecbbdecd998e60e603ca55257d262d2f68bdfc7a7dcab17a07775adbd35a6c380f664b54dcb7d6f1dde15bc0f8241a3}
\pessHexLine{de6da0706905c5479adbabf2e4f1672e13751c945dec4e99daf548a81f2a2b2f15244e72b450b6f9229545491543247f2383b9a05ca5b254d1887a7df2c8b6d1e89b46f6a6a3be2369c7f2de842939aadc74d9eb1f83d5d4b6134f6c8bbee2f5f37d25d1e5b460b5fe0d76ad6d95806ae5752151c231eec3975e93aa6712ab37cf2d0a93923f79cacc1cbc2f74be50899cf8aba80dd031ed95ca0dd4d707d326}
\pessHexLine{0b31ad63fadbff71c2a6f1a0e7da3f841cf5f6bdf41b31fd88b2dfbb59856f775d112498c43881e3bb46fdae79353c3ab76e1337dbf92b30371b1ee4d99d06e9bcc9da969d9b6df8a31fdec0dd350b3c388b44fd0eb30337997e9071a3087796143694241ff4638f37491d0707c61fe7b02a8be5d5946fb182230cfb6b0cf8476cfabbd866d72cca2a05fe22a03f48cd8656f749221b0544c77dfa33777bd429}
\pessHexLine{b463eeb6905267b5bd0ac363043f4733e2921bc095cdfc37afff710163323e5b92d398451f628b7593904409f91a49cfb9cc063f0152e77c4352f783bc95170fa5613b5384691e873c0d5870eca51b68b4f40e121ab616d72c071becf6baf830721748bb053d7cb3d6de583921525ee14b2bf4b5fc962ffc88136a5bef18acc0acf24b3fcb050f7f7abb2b3c20d30e1ecec5b284efc151271a084ae6be926e5e}
\pessHexLine{47e20524f5e73d778dd3610740be81bad5ed858d4d8fddfbc94036cc17892fa71065669dacee0885bf83e43a7bbb94cab7865287e5653e6a478e99bf72005d5b8c8ffdaf04d4b6d0cd8f2ff5af033c772013cace6f028a57b8d66e5fe96eb6b761fdfb4367a6efd4de7e697df2ff52583df9e929c8bbdb630eabf7c9a899509a74614b0fb37acb54f10187797f716d0b13d3efc8f6b34eb6b8751d6c76bce8fc}
\pessHexLine{f874300efc0c1d3832a183427727bc837777fb1f1eb9d262891f1200aed8d9f9452c45e295f106475c19ce6a855aca3c43d192a80738e5aa0a1c125ec3ec8eda498c896cc0f9e09135f5de50de9eee0fa35627e13a231e181fb72234e144719041e7470deedd29e8f4d1ae75beed20d58ea1efd22bdeb54b7c7f7d62270a7e600576b4dd9f6c36acb59578211073be5c9aa40505dd29a86e03e0adf5fd652ad3}
\pessHexLine{d05a8d37af40d805017bf3b0ee09b74aad6126db375dce437c19eb3c463c632a34a556f38dc91015a859e1b4ef44195166b87f906b6e235c31340d73db93fb1b3d7edbea320c32a48b63db6b5ae618499922ef8f441649ee511625df0686bc3b931f393671db14bea7f8ac9d664f666fec58736fc01e488cb8077e6aff2f504b03041400000008000000210048e5f2395a080000dd1900002900000075707374}
\pessHexLine{7265616d2f504553532f5175616e74756d4e756d657269635363686564756c652e6c65616edd595b6b24c7157e9f5f71425e6636a3de5d39f6831c85ece8020b8a762339202c86a1a6bb66ba9ceeea5677b52e8e0d8604b3ce5308843c058760480279cfbbf34ff44bf29daaeacb8c5ad2accd82c90aa4eeae734e9dcb772e559b665195c8c120afe6890a49a57956187a7d707a1afcaa12da54e97195ca4285}
\pessHexLine{7b599a8bd0f411fe926588c2539c86b174327f712eaff3ac9453f24ca50c8dcaf460f074eb47831fd30b0ac192482369a1b432722b2f64a84a9050998a24d992d7a12c4b2a1b912fa8547a994832628edfaa24b0e4a29011cde5222b24818d9615b864494247846569146f5b06e46d11c9c0b109fe6ec9341e2f25a55294552153a90dc5021f0454bb867458020b94a1564561485ecae26660b70be8805f685e}
\pessHexLine{081dc674291215090325942929ab4c5e99b1ddc9c4b23188344b808ea1c4ee25af0d2afd1b9d5d69f2b60b368394067f30d87a3a186891ca128e967d516a9d9fe5125e0cf127a2895abeca25accd8ad22dec4b5dca89f20f2f9265562813a747e28a5e17d95ccc55a24ac351d7a6c812f2bbfc5a2b38393dcd1256db077c5fd9a80a786270290a6523f3db942e68876e7fffe7cfe9fc587e2c8b8c2ea6edfa30}
\pessHexLine{c2ea211448e9f6cb3f31dd888662e5dbc7c0155d8c3a32cfe8884e40f3d14d2e9f402e680d1ee96c4ae7fb084bc4640717781f50bb7a82d5e34ccb343737f6a54b7ad2d5691fb24f1167436ea7a15701aa855924b1ea3e7895bf193192b7e8a3587a9434a80c456e2a4665a611280efb3c2b8aec8a717ae36003fc18d629204455830edeac9c80482ea8149c1a511d501aba252888bc9351ebf4e0759d014723}
\pessHexLine{da81e14447881dbbd4eac9311dbeca2dd28767f4dfbfd0d96804b2cfe87c4abb3fa785500968ec9709edecd0bce4cf80a2769ff9dfb090a6b8b1a27acb42e0d57de16c62c208b9b34fd66f4ef5c9889e3fdbfee9a816b96ea1a39a97f02a36472ea7eb4e9895556ecbce46ceb0fb0c61cd4ee31004f2fa06efde0d8e229e0b06e3b7ffe6c5e039dd7ef537c2c336ddbef907ed07c8e44a925dd9edbe6e8f6a77}
\pessHexLine{dfb1e48ee9302ab8926a1943f5324b997f0469cf686717788010a5a3cadac0de5f4a8d644dd4a72875a0a42ba4a60d8f560987a65824f635444d43c8c0a1627cb7bac86b44a30e5ee3af197e868b4a53c77a96f476f6ae6061864258ca0255abbb8b27a18d61d2303f06179808e53956f7c383a18cac9be13195e91c25ea7b0065e2ca179e627e9cc03d6f3890df25e8486f093f7ff30eb269658b5e38adc3a7}
\pessHexLine{44efe6e6154f5a14edada2a80805f74ff646004fce982600173cc1d20805ef338a8da5fdf63f545673b86defc335f475c2b15045d902042c8e72d8438a212143bd04ed283068a6250da1586c1e2c0ba1ed95c3d897e9c34a5bf38397fa139e39d0c879c5473a910bf3921b6a13f1a391e5f5c308e2fee60b4ac694d898b7e49e5fda1cbafdea773464425577adb1fd83cea646a3bab6d4d2aec76d2e21af0e6c}
\pessHexLine{733fccaa42c9229867d7a7556a630ce1d735f3be4c8c685118261293c00e0d9b91c703a2a360106649e2c6935d0b895a8f8b33705ed0cfc877c5201445d496c043ac3a9dd0fe172a91811f3f86ab9aa65562949b846e6a83468c6cb2ca36c9b16dd5feeb889ed27b76d987e8bedadf81f743e6d1d0ce5a0d9bdb74d4e03e9b1b8110dc7efdcfc998622017bff9e9907f4d0e6fbffe1793aec898c5a204be0bcc}
\pessHexLine{6066566234f4529d1ddfd927deb12f232992536b6ce1d967188967d96296aba5cc749cf1861e1988d208ca82d5ce9eb19f75a1f2e6d5d46542c79f3627ac361ddcb760979ccc1e5b13d680931c0e637f358a20220cbcfba2da16b4c1db55ff8de35e57bb26d24422cf931b72bdc85c653313ab2272002baee8dcab36aec72cb8269d71ef9ddadae75c6ba93526da99ae52e72385eee00aa6339d2b13effa78af}
\pessHexLine{d9d016078c3e1cb3ff216bb091011c92db3ffc7dd051d90ea3af34d73a1d161c5c56a3c8580c8f12a5010f9f5f64c487231c942e5c98704691ee2c54de378df271cc36acfee2c91ee021eac88e9c40f16af1f26369df240adfb20dd2f8be0657dfef3c50a6c2e07865693bc5aeed71dc06b9c93dd69d7b236045d8012d29584a8e085baded376f655204cfc7d43c630eec7426efa77652fd3e2de9539c9a4e6c}
\pessHexLine{77dfa1931e2fd73dc67ff65d6b3f90daa1d0ebc8a3e6100b8db8a63b713b69b70e8e7190cfd763f76e26e61a4f9db8747ce014773179787076834a1c6ede17d7a16215b23351a65150ce6bd5d031c26967a6beef2cd2b180c7ec7a485d459295e30aca25eb8e262c0b2d9259a3d72c510b58de2dda5d8fb45070bef1414704198e1687607ac896718de631b91c0c58bd40e94f0e2e9c9d251f7d676a51d6435e}
\pessHexLine{3dac59c577deeeb4e0226495115e9bdb2fff08a153aa6c358a2f7db370ee3d1449890e9ba8d4e30bf5dc174b68c0479ebe24fbbf9cfb1e29a63f9861eeadd2f80791b1fdc3d1038391733c94b583d1e17a7fa84787be4cabb79bbabebc97559a5d62af7e420c2fb0da2958f8fb21a45ce806252aa528a0358e64dade17e25b2592e6dad036696ecb4ddf9e54d1122d74adebda3b20db5f87bded2e4845eeee05}
\pessHexLine{26b55b79caa227cd00e70073702dc3cae69516a62a44f2b2de770f0226f413da06cfa955baa5754630c509f222c0f8321864a9329dfbc087aef0d6efe9e08ba602acd98df94f85b277e6b8e3a11306229aa9a3ddf53588f5efbfc60e1e9150c3bad28b2c89eeecb79950f037973e927a4285d2312f3739d8f75d0c7573c51de9456e8ff46377c2e7c1925fa71f12a0bd14ef2c4c73e44074a79af1adeb3314b3}
\pessHexLine{d5a2f398db5d456aef543e78fffdf73e60e41e0b1324d972db133236fd564fdadba9131ccb82f202edbba66abf0c57aaea49e778c963792ff4c6c4bba2b299198a6ae72d5be071da1c2658d26688a87db56a75bcbf32ef4b503cf49f00ff03504b030414000000080000002100e1826fa294070000bc19000027000000757073747265616d2f504553532f5175616e74756d4e756d65726963536f757263652e}
\pessHexLine{6c65616edd59dd6ee44815bef7531cc48dbd747a76d995560cacc47448046277182620ad76145ad57675bb12dbe5aeb27b925d21ad105ac11d0201121277bc03f7f0267912be535576db69275966c2c5321713a77e4e9dbfef3ba72aa5ceda424651ddae0a95922a6b6d1a7a71727636ff792baaa62d9fb7a5342afd588b4c9aa975a7ba354a9a856eabcc46d10f5fc9ab5a5b794e61ad9569a37415454f8ebe}
\pessHexLine{157d9b7e914b5aab4a35f24818d5e4a56cb0a8165926330ab2c8e2672a495419a9c692489b561424caba506b950a9647afb5c9a288c5555e45ac08fbe44e14ad68a4a5864fc3766dd4e7909f6ab9860025ab6646b5346b6d4a4bc60914459416aaae55b599616159b72cc06e5b612419ad590fe8234cda886a03099656d7541bbd83606f1196b58daaa49d45c6b9c39d8fd505aba24950762d3298bb312a9b39}
\pessHexLine{71f24aa6add7d44816d03865ecdc394a1aa34da46c778cd80855d9c68985491b55ed8d862d3820d5c6c0e1909b4a0bf5e11539a7939d34d791c636e387c836aa2828936b5617fb5ae82f0cdb236be11de2dd5f61ab95f3e8e8491455a294b616386c2243ce9c1a51a46b59e110fcc868a1363f839b05fc6ffd44d8f36c14ca30f8627076183a833be427b281fc7ec89d73ac4cdaaa6624f4854ba213e7d1818c}
\pessHexLine{13e78a83e167359c7aa54a1cd0cf45d10e49295670d017256de929ddfcf6cfbfa657cfe567d268da9e539c61f0545554d2cd577fe4e98462311afbec139dd136e1843f72510cc93d48be905fded45c70000ae48f4134bb64242bd6b2b9a6549ac67b0a71441010436d6419842ebbe5cb15271cc5352dbcd650eb22a815fb0cf9912a6565f9c46d92d0d388f02fc4ee3824febc0220ce7ccac7b7e782197c0232}
\pessHexLine{912e12baf9fd3fe8037a42dfa3a71f010c90988b9da49c7f9dde1dd4ec65f45b0c748ddf4e1b36fbef534a1199d788e19dc2974c177246c7084a21afc2cc526e97fcb5b4db7327a42a0037a62c7ae5c62b5d557243f1cb10826ebb93f635144ece7bebb7ac2b0b9aa7c2364ba45ffc531e62839279592384b97eedb4a04774531c074761e86ffd4cf09933d9d9d996fd80bc0299225a49d47f6ff789ae2a2435}
\pessHexLine{7355a9ac676f51515b83013a3edab4fc3fca4771edb9d133fb101a1b18928d527d30dba5f93ec973fe7c977e408bc46919e7db4f31b2750622fb9beb5ac2ab069b6e7ef725a90eaa330f0d305c92743b4f5996a78b1746af15a833e81dfbd1509fe6655b340a0c962a20f4d6dc4a5f9db5257b3bf15eee14bb84f0c00d017d375ffe25ec3af1150b79341ffa8243768910214eeff4c0c62e27f73d4c7c770279}
\pessHexLine{a3823c77749f2d277c78a7da88e9a75ee585cbcb45c80c781b15cf857d596ac844ae52be981e3ec5f825a458045b90ae10f057f71abb0ca56b46cf3b1cc0cd83dff41a9f33a7580735bd7e29c17d6eddadb14a34c7d87530eea49c536b810eca7dee06d0384ee5615f9839bbfb910d576794704eda508c878142d94c1573eb1447bb2a3ea6e6bcc6e7fb2e8cf5372a89bf464d417ebe2925d251601a2ffd78ef}
\pessHexLine{e103ede5d0c27bd55fd045804c47a001399eee7e85f33b10719db8f9ea0f84fdc3b3bbd464c26eabb52eb2db2be82ed344863dab6b0605faac9cdd77c1ee40acb798f9d73f1d40023ef28b193a883f1999b5a9fc49237dddf1c85eb192872866bf2d0042c62c830e1172e27baa198848313aae71143fcc3fb705d293be1a385aeae9c1fdf84dc81776f107830aec7dfb4085ed1495dc0c4cc9a68f5ccdda7361}
\pessHexLine{37ee0ec28dc3e68e7ebe4f665d0ccecd6577c05d45fc4dfc30a6e5e4bc6f35a61bcf395f2f60332d118a6168a7da2577d769da4c06f6608c8034f2c5b42ef9cac91b92edbd2c3ac5a0c1436fc6a30fa5f28c263961f939faea19d97615be5c50f8d33b083749d5a81d18ca33f5335c5a3c331b5ca44481a3dca56d4cc716dd3477238eadf7b7436eba117b0bb6ca94bd1c51b52f5fa32635feaf3a6950ccff86}
\pessHexLine{b450268650daa78c3f6eaab2bfdc4f0f55f50cfea61aedb1c85d7b9af325f8804e1ed9059e4b96241a9762f75348b7ea2e883fb66ee73e257f2c3251a2345bdcc08b42bf462aae46cdedc16bc72c3c031cb997012ab4703d063f68b89c84c2e17ec81751dcd147b7f2611ff1947e19eeedf11de949fffe2b2db42e9822e19bb07ccef2290e3cd55930c795bcf958ae1b8a5595c92b2ce607124e729f3a534f42}
\pessHexLine{f3fee5e0a1fa9e0caec4a98b6223479679a64b75d5f02b07a8805f252adbe05085eb6f3680b23622856ff2eb9a1f35acb2e3be6b2ff4ffaaf9da41b87b117938dc035ada497eff820b06aee622c22ed9ddeab8864f306f018e5d32eeb8deff908bf941dbf5ce40bd1def3824b9fb526e447da14c7a473d2ad483f31f486e8a274a88ebcec2fee9079b1088a49ff77674f1f1253ff47663143e8c5a84219066e7}
\pessHexLine{30e6c39e27c3fddd83f2c41d2bd60deeeacc5dfc6048569480aae0f27a347e7c65589a36ed1f62d107ec792f5c9d8cd6eb112c8388f18de8e29b0ccb439085f7dc49b4c1a87767b416859549b81b9e1662b36fa7473e3ed699e40a185fca66b0717f47326d4f01f797fcb72afb8ba1aad0e7d6558a3be00bfa0ebd9730c2a7719e4ce07a646a9f0f133e1b02fa71d829889c0ac5dd16f013c7be19ed207d5067}
\pessHexLine{a671eb3a26c66168d96e191ffe0470084c0982b8fba5fd3f504b030414000000080000002100cf0084f2661100005949000029000000757073747265616d2f504553532f5175616e74756d506164646564457865637574696f6e2e6c65616edd5c5b8fdbc6157ed7af98a20f255daeec7582a270ecb456ba060cac53679d072386ca70c991442d454abcc8bb090aa44e11b86fbd20e85390a20890f4171445df}
\pessHexLine{d21f90ffb0bfa4e79c190e87e490a2948bd1beac56e45cce9ccb772e33a3551214111f8dd6c57914fa2c5cad9334678f4f9e3c19bf5378715eac4e2e7d9e652797dc2ff2308947a35f3ee397eb24e353263b65dc176f6e1efd68f463f63879ced3a36476943f4fd8da0b82309eb35992b27cc119a77178c01e24451af29465de6a1df174347a17de6ec4942c83973e67299f87590e8dc28cbdff208cd919fbcf}
\pessHexLine{5fd92449a2f7df60d82fcc8b8067cccb591807a14fff8e22ee6539dbb085b7e56c1679f3aa29fb80a7c998e15461bce569c6151d79eac51950b9629e9f670c9683e4cec294c692c36357a065454cc32efe4546cb823e8517b1b3a380af791cf0381733afbc2c1b7971a0374a810369166e797425289b85c08f2cf7723e1e1ddd1c8d626fc5b3b5070cd0e5f01838c9034d0e09ccc4321f3e023609e7bf5ef3d4}
\pessHexLine{cb9334132f64affb6202dfc33eac4ba4378f8ed87db6d605a7781f842b1e67d0cc617c83f4e70930e4f902e6d8a060bc28e55e004b11fd593263d07fcc6025019f4951feaa1c84591b76875dfffe535b7cb03bf7468c853318eb1e3b4636c5f0c12390cc6df61b66bdede5e32899dfc67e47ecd8663f853f23944d92f255737417f4b236c32d76b74501bcbec7ceaf60da229e2551d06c002f32d41776f78d37}
\pessHexLine{614d599887db30bf1a8dc218841483589ab3c6fc3dd0abdac46fcb47adc96db1e2ebcfbfb24cc46fec71cc7f72fdf93ffad6086c765146355ebefc985d3886c5de23465e0c5c347c7efd4fb052d055a4f196039d580c66e1c6c50ac9aabf771d96cea25e72cf93220e74a93c93bcd94cd91d188e018dd77ff8c240f9f5cb2f0d4fefc27a6e684224335fd07731f098f8086fceaf5cdfcb001416c73037299820}
\pessHexLine{3f2bced1aa69f2726dec5963aaa9682b865fa760643806e82050fb37502c9a9f252b3ef76820d130223a50697317f5d6cd783463568c8f85066b8d0bd5b86ce94672326a95011c0312014e348973604d0ebbfee42fd0b4f0f9c39c4fa9879f808ea6850f3840df61011585f0257dce9e81feb859e1fba207d35618e56a8d7705879138e0960b6f80c596a60bb6ec1d4761eca561be188db6f0e99dc30a3edc00}
\pessHexLine{5293b47fab4bbbfcf76c3a2268802967e1e54380cb4b662d36673439aac299cdac14bebdf72809c8629800ffd272d2f1d68b1c062c4e8063e22f780b7c2a283d238d8c93d84f56eb2227a268462f6096a7460606fe19a87c01d32dcb49042ebd50b8b4c451891d844d1e34a52715750456b7008f578019d51ac167289b80795db1daf6428de4d4564f9c46d261729d6738526a835a7b2c55e6a0e90c74717426}
\pessHexLine{3b8a4575d57168aa71ece56f81e7743f00f7e642bb69ef92b262e5224d1f3e0252dfbd5af31b20ebfb41f056b25a3d4ae2240cd8a3697bb5b3fa6a1f95cbb3ae5ffe8929213806cecfba388f1cc0dea9036d2a46f811f85e707c11fc8f6a7ffdc91f71f08ca346afdc59188177431bf0d66be096f6ea3c5c02a1450cf4b8ecde9bad796d810c619c0357966cb1a415084c94c3acf8ca2de270cb5cbd6dc81621}
\pessHexLine{75804fd149cd3de697b9860c21599fa58d26e81d837017a13dbeadb55df6b55dd6db6eb12980c43cbd9fce85d871692539a83c9ed49ef2a52bf5c2213040dde01b617748a6e9e9126cbdc830ea5b6cf5e5a76c916aac02436e6933b91b52e16746c59d9a1b4c95676a08059cd34ec3c4186d98599a5515341e22d8cb3122e313004961a94b5bd3cb66130fedb6eec04060ab060c750dccee49ec6d1b497ba296}
\pessHexLine{f24aab51d3ab880086174aa0821fe4b38414174d8888449311022c21005947f692a2b598d66aef8612818e07a089700d7b83c9d2841e2678dd29266bc7f09dc232cc37405a55548354a8214b0f2ff1035eed1a1b16bed4c635c3910a43eaf638041c96658021fa2f9610b484d392cef2213e0090f6e9b92b85b1cb11ecc136498306ef047f880c359017925dda8a0e1779635671a3a2d8228dd273cbcdd13b0f}
\pessHexLine{de0538a5ec6fcee3228cb9148bc3302b0c315384dc02dbac29bfab324dc89f0c010c75c6515bb6b0add982c0abfa03c10db16658458bb3b474493b4da116bc352eb8c3216fd9b21f73cb3574864486a5982222c50becbfed888df6594f238a7aa666e808a3a603d649eec50d380a927249cc8187c88ed648be69ab308480ade244dbb198170659b31c60a771dd12326c8fbbac90b08ca634dc56f6b134b900ec}
\pessHexLine{6d63cc598bc040dfdd208474253c378661ca4e3110d7dd7ac3419964505aa2242fa1da08b23ecc2883c117194fb718a4c0530e3a72254a300ebccfd9b2800411ad56e45d648d6dfd35470efdc2b41a6a8b3a2aa5acf3b75b79a097c37a5f13a412f3ca7cb774e04dd39b6ae1586528625d3272ed150b6bc65b9573d27d93921500be53f16f2a0b4f34435e49ab2cc95552a388944a4e5494c3ca5a88353ade01}
\pessHexLine{9340239015453ce884ca27286c8a9aabaaa25d4acaf8b282cf4b099f97e3dbc26aea32ad0c01cc11bc1e24e41c86be1c1f970079d90b1c35ea7b94ac7709a25b9d115d0a2703407a5aeb21951166c821261b0b8307278fdf1c667c3cade7a07a9b73a0cf212ac7330f1881b102f2a6998d766344a5d542671ba688eb73656d81bce903d414eb521964254afa4406800c4d958228294b052d9fbaaf727824f99b}
\pessHexLine{cc3ae35e34ce36692eab232f44b0413aa1bdb48ed991218a86416c599cb03b46531a84d44bc5312cc15a785430fc882d4da909203d6ad9715d9388219e4d555a93dee0fb3e75f90ef4a24e2ae8c5b6312872c3ddb8e27de35da3733243fe4df749bf8833c87862f7679553dd293acc056f0c6b765345ddd53cc8727dde2a66476ed3b0ab2212f543313e96ec40a7633e1fafd629091c0617689f82cf33267582}
\pessHexLine{11384b35955eea24937331c6f77183c592d5560869cf6c15322dcefa8322d24c04f06ef52cb52ebde0c1236ca4db72a58622c973baf848e5c2869a9a46fc01f416410c379e1c5a585b8b1dd6525c494e0983a4ea069492fb64d689a9863851fad2075902e8a830aac2633f0ad7f055b8e1fbd53edb099b5038d99fcd134d1026f0d92cf4434870c416c02e2a6bc667e0d49e442a18035578bda90aa2d4d1daf0}
\pessHexLine{c021a510caf0a72c7737f737a4faee62bc68558a895412960724d6815404590ab5ab8057793aab93adb8dea53da6fdcb4685be4933d95db186b06a27e57d36685c4e9bd7a8c3a2a9d330fb2adcb740b3dd88bbe16c76fde22322bf0366705347945b6e9544de8507a2bc29a00b67d68c0686850f20572f8f5251f68e6c262dc2b68523d6cb013bd83d2a6ba5cf1079c12a57aae439c43804370914f6310b8b4a}
\pessHexLine{3e2208a4e0ba14949408d2a6024e50b05b8d7c569786c3687b00921d4864c94b602d6608ed1d497bef32047f17610cb20d415622fcb868a3b7d99e2f34fd32d6027406188aca9221d2b78aed6f99658ce58c8fa302e74ad1d35aaf83bb9e94b1d60d53ac659b365ceafcad3b816a0ba8c477421b0e48a33326252f2d61aac58c9174df03c444c626b1e3d5896a7f1cb9a7552a2e3a2b1d5594d427cc0b4d987a}
\pessHexLine{fc5545520d59764396536d15c80c5b05504639ba76971b1f54e9b8608b8bba6eb5b85db144c4b22e2051eb59327bdbcbbbe38ec6331aa11d8b90c661a67ec63113f3739585cfcb832b7828041f6e5499531dc801ccf454865f56462165eb48dd932287affb25bc0d65967bb7430b7f6582be474e7e009106d03224e77de855b2463434eef8d6466c2150a3f8e3c801fb515fb4714b5b7dd550a2f1a01f3f2c0d}
\pessHexLine{b4375ada3c04db61de8ffe0ec3d5b77e320c3e94261926efd12d8dac21045cffeedf5fff4b52d1836f55220864f1cb9ca52a2bac3b6ba4050954a29836cf973c0ec719863264aa0002f83f2744a8658d38b41081030c71f4a26146e8a13dd0689d8e6a240e9e77a7b393202402bd013531931fdab6379d0c65f5aa8e3724adfc8132ca41a64b45e248440407171275ec1166d9c54cdd9796aad2a82d3bbadca8}
\pessHexLine{aeb7f0e2393f6c7ba3948ba0ca3d6c7fa212af6df4d02297306e44883c51386f9549361caba8c5606db2475ca9f4ae3cd8bbe62b8196f20959d9ab9459cb1708a3b7f51ca1b6697e38f34b801ba2160de90faec0d5ccb0735f5dc5860316d0dcc154a3ffbf6fbbc343d29625b3540a88a785a65ac561d0f18e5eadb0c7d9d56a256a1342c976eec35be5463c75b5b522465ac47b24ced224d6f210f01e29884d}
\pessHexLine{c735e9acaa186448060ec4750424da747147768e3681ab1344bad5717517930abde044232ed6822eab5dd6c1f782dda80bb56a905d9b1ed8ee6899738db154e260a823e88da59f69381541ae09a5be7fa97439266b98107682d5d07186b8baca9e9af04e9b5534578bf9c09fd836b1fc15c6dfdfa5e40e90991e408b80190c12febf5da6f23740bdf16e00fc2346bb1fcf21a5dc35b4bee352dbc9d96b81b572}
\pessHexLine{02bb515527be4d12d2cc42229e335f9d4e663bf950ba8183b8f19d7042f97614b29e3c0d45cbddf9944f4c3a382debc8a0a4c5ee0dc987817267ca2f82ca5ace0534b5b2ae2a868266b8a47acede4afeaadc451aa29753573917fe7b68c22603791f75da853f27e21096850f5c5b3c50799de9dc46148578bfe191d1b5a8d775d0a31858e0536f950834535e2110e73d436d42969a0fd0d66b2ed561ff36ed20}
\pessHexLine{df00a2fb0f78f0961af4801564a9df53443ad52f4fc9d5c8d3aed72f5f96194b4a4238751afc44622a0208797136cde4c4cee9e9482b7b690390d38fe892d7217e68f7da5fb9a7925d754aad8e23dc27b4c97893ddc699b59af540bd3aa994c914d97cabb0a44ed44e1dd827d2f9dff3418a866fe58beb087b5800237dd5497928590beb5a104d21a056ca6846ddaa03346b98b9c34a00d78ee70cc570d396c0}
\pessHexLine{b45e011daee408fabd7a5f3a7143bfc34ca97134a6bc1283876344a9810d3bcfa86eaa88945f2741bb1741ce32ab9d6bd5a65217e3c41e71c4919798a48b62103c98810669b668ae19f9b6967c553ec6551d5ddf5b0fc6e335eeb20f05e5cadd7c1ff02c284184c67f31b516aee58e20b2bbc4d80fdd1ee2fe317597e47fd6387cf51a7ca5295f15dccb7adb7149dd4df673a2d7144134f0da8833a78d8d8a03}
\pessHexLine{3c1ffe4b2229e354bcca8ae2a86cbff07123021b6a5a581e934015dc818132bc6946ce24ec5331b99c9375c4d00ca5ab083a6d9c05396d14eb702bcc638beaf2db1d6872aff3341bd8a717e721169de80b196aeecec1466d710d1ddb9556792a95a7ba3d9c2fc26c4a91b44e64d67726a51ead69675062510aeb0abe4af0aff4a2e637347d8e6df3e547dc88265a33456910528d569ec7c18f0aaad270bec0c6}
\pessHexLine{c0f471c4e590d8845ec8e32f381c3cabfc4ea5264fa4eed08ce27f5333a5f51868186e153fd5ee86c95d13f6745a5dbb913768e42f4ac0bac46f33c0772e2e46838059a9c7b82fad45f0d9a6f0527e9426090438deba7ee05f9467e4b8aedf1dde2fce30b238a3ef744b5d0af59b8fe1f15342d6b20a2c83e34fb1d7e6a91aa5dc0df2bd34604f4b847a202d5a6c063e4e935918f131a76fcd2310e065f210e0}
\pessHexLine{d7c77b45df7c8c59c36222fb4fd480f8e490d1884835cc04099ba8e51e469e5ecd6b6248a333d7272072e441baeb975f0a92622f2f522f7a98cbab036f01324daad3ac5fb0d76ed7bcc1a4ea3a188fad30ab1e001165807908f166829bb70e276903ec2666145b4c5497ca57e385df34e5d02ef33db0ed22c6132bf8ab21a096104282f6e10486b377a02604207c86273aae3fff4a476f97b90e33502fcfc9c1}
\pessHexLine{c01387fdc215377345d4d519be105777720b450401fbcf28602fbd7743169d0cad18820bad7ed6c3061a3b5507afc187622db29dfc0d85f6212b51ce759b5becf256b858d4847e0a632c7e0746742644972c037180204a6d6a8ba37e12d224afb38df9f9e481adff9a858f4af13000237822306d5c8983d6ee7ab94b3fa3e32ebc684684a1963cd06e92f3d6186b21ab9398a7f32bfa3113ec27fac8ba106250}
\pessHexLine{5780d52b7d0c9fd07b708d0274bb98834a77258f902eb83d3e8625b6eeb36b8ae2b080fb61a0b6d7e1d321cf279220378cb70ede2e121951eb84271d07e620b0be9fe7f92f504b030414000000080000002100df23a82fd70e00004633000025000000757073747265616d2f504553532f5175616e74756d5068617365426f756e64732e6c65616eb55b5b8fdbc6157ee7af98a20fa5365aad6df4691305750c}
\pessHexLine{3b300ad989374591180a41894371605ea421a95d6d3680611441fad60b9ab70245e15fd097bee7a7ec2fe939672e9ca1a8ddb5e30648561cce9c39732edfb90c5354499bf32058b78b5c2c9928d6956cd8178fcfce265fb671d9b4c593aa9582cb198feb56f282974d6ff22c6eb25c2c260ff3155fc878f25c265c4e5e546d99dc32f385285793cf79559cb54510fcee25bf5857359f33bdaae6cb465465109c}
\pessHexLine{1cff2af8357b224ad170b6cee29a1ff3ba11458caf99c49d80125be08f3a08beca384bf8b2023698a8591937ad8c7326ca86af602896a2c90ade88e5843d64cbaaacb9dc02a92d672be08537522c8f614cf03ad0db704d9b3540baa91aa0762eab72752c792d9296b322ae6bb6d8b1cdcfff39994dd8a3acaa6a6429660b51c672c7800c0f245f89ba0116ce8103366371c372106b03d35271c11356b47923d6}
\pessHexLine{3967558aa4703bc9d34a7256b7692a96bc66f084c341a1f49130ad1fb696a210748af34c00899618a8ca7cc7f26aa50e2d96710ecf455cee8007607e121c9f04411917bc5ec74bee29fe0b14f4675aa6d59a97ac5ec29f847d2656cfd75cc64d256bf542af7858ac73016c2abde8c1c717c076fdf8822f5b7778c0ac822d70192f80f7ef36209d5376fda77f7ccf5e3ee3df7059b1cddcfe9ccdd1268ed9331e}
\pessHexLine{c3191aa3d9b1926b16e75b1014990570dbaecf63998c41d1c5ba6d6000d4644c21115b51035313066248786a163d85ff5cb070073c7c33ab12361b296ed8e994850fd811dbc0bfbbc916ece0237c79a24667a380a828e3ebafa75f1b22e16f43639b11dba94d8048059a740f2eca00740e7650781c46f4d0db2760f0cf8d3bbc1db129d34bf1150cfd73640f744254a62026a024cfd94b9a19f1cd1c9eb318ec}
\pessHexLine{2b43dd8433b3f0facfff62f7d40ac62fe265131555122dd1aed50926256733bb98e3e2a15d4194f7e1ef0336a523c021f645ad2564561bb9db61cd360308a933e2819e52c1f324aa0186f499323e664fcb6692e655252330830850e2114c7787f5109ebbac64a1c8f98a00b144550a04ea262e973cca1b165e18eec24b23ee30835f5717ec985d5eb14fd4318daa94222e40259796ff78bd0637b53b88349d14}
\pessHexLine{6b694558e3c47851c37630ce32788130d6c876093ec93ef9f8539623ec8037284779a8e08a19b80254acf93a0617067f48655530bee5b2f38b46c6659d23ee011089a656a04b5e628e4f04234dd00a000ccf5afac837cc30533c9c1af7d891e548574e4a22f78d5ead99a091bd65576128c910acf63720d170e78fc156246623cbc52e02e1c08958b688132b43f8fd1b9c9337a8c0b26aa215f767e0e6e13d43}
\pessHexLine{f813e5ba076d1c2217dbc0da9c37ec953a8f7275cbdd5b644c1fe92d5afea5dd0ac5871632ec17c7ec95b51ac7c46f732758665d89b1e3101d297c07118e5c7f622c41f7612f5fcdf5b3ef613d1f23c386f8a32c5c3b1c5a6cc957ea07843af503a48fb2cb3673e754056e0d53c0c271a69e14e53c6db4eab28d337d89b697f724115a3bda8c10f11cf9f59995e731b0a8a8cc312c6785d58df2cfd3e941878f}
\pessHexLine{40cea441ebb8cad2e1b12dd32a4fb4c1071db7a4edf09630e03812d8d12be7b16f03041c60e42bf950ae5898b625d32ec5a69f2af7d24b47165a87e288e560342104d087578b5058b1ce2ab24b83a34b0d90d638086f1ee714d131f15966954c2003390758a1244a93c04caaf4e3b7421900a9358ce272cc663cd0a10911918c14c9105e35b151bac28fdf82caafd4f8b186577aba4214d102b87efdd3234808}
\pessHexLine{727e3181ac9385e6e12939091acd0b1ee793b5805ffe16f0e7cd081de43ed0b0aa40b74f786ee6e1f800079dc3a3b7d37c62aab34df488ba5d44438be27295a3bb5f75ac3924cca00f12a8a42177d3b3f1b7f2bbd2440cf6b2f74ec71c51c2d62818976fc50abe0b7b4c8dae1c2e20ed5c6ac1478c52a813c3017aeafe815ce07987430ce250449c46489316209e50f0e4f4079957a2b56785e456548995f481}
\pessHexLine{e34d875f93cebcd37740dd23c2a67b5676ac5337dfe83a6b1c406422353f04ba8645b22a703482d3b5b0203cb7ce6d5c5a9d5ec1202cd4c3c64128130297899e6a60c60d887855f2b99fe50db8d1486578fbde45b0acb9f778571b6e50571ed3345eb608d44bd41f577eef1867847e69f3a0b22a5509401506a6e984269fc7eb1b9216e3cc0163770a9cc181fc48a1e0fb24470ad2d061bad8f67e30668f2b75}
\pessHexLine{88398c6616a4a687f23ca4a179d6061bbaf429d0e86887540680db9bde29f160f2e7b16f50d5a77245369bf48dd051d9948c241cd86434648273cf820e99d00bac776f31a237ca8870685237c9c3247994c512b83eda1b0b8f411e7ec8a31d22d2f0e15d54ddd33184729ab20f621ebe5d1816fc839854d3dbd0dfc2dbbe73a737a49b512f6af5768828b51aab8d9bea91904b04701cec506737c0198af39d99}
\pessHexLine{3b763c1b05e015c566371ce873b9aca0067a866fd0ab5d326f476e1e457d9997586b6206a5d2e2eec9d4a2445d3f4597587200b5b949c2b499762a1f836ee05f90d2f50f7f71cf1ac549325755e24ab2fb265f534c18c58fed0a0dea146e7b6300f47b63503e8f0357ba7adc1ea3375ea5cf624a1ac9d7862c1db1fd66877afd936fe9885e98e21b1da9d0e88a66d09ee6ddf6755b5811b7bc86345af77cae7f}
\pessHexLine{f89b3252dd5ab9fef1afacb1dc8c59ca1a543266e9ead5f58f3f62b3b2e6cd4412a6a9499637d031d09f51b70a1eafd825b6792053a7ca923d8973a8b5792e40045d03e51e93693ea2e975bb5cb2c25920ca0972df96628b91127fab8d531616d85619a9b41c1ba36a89cab45f715942d924545f3355fd55db03458960fd8fef74668e92dc4fc87f4f64a26ee19d404aadd228151e965ce82b7ac4be650d757e}
\pessHexLine{66063cdc6695cb10f0df4143c3d1a49a3d5ed80060c0b4238c6143e01c36daa3cdf98e304a7775f610bb6a450f3da8963d65663310829a77fdfadf0ab3dc540f8f56d69870817ec92f87a1a19f056ac016ab8c2ace01debd7da50982bdede65d4a896c8f35c931d3629914f13ab20bd6d5f9e1375dbee9c28ff651ca4dcd1c7d085d7e802d1a85ed79e00d1a74ede4c82ae96e5aedd4bab7e3212d0f1ba6129d}
\pessHexLine{366cf44e404c7546d52f70de28840657a7d790af0332404ed3582a88ec64cc9e904835b07edc87b1b96900425e2c16d8b4e7b0a177e9b1ae609b7301fe6d6f3bbcdb06e7f6405f1aecf7011592dc86dbb765b906d53b684058c7ecafcb7db1b3e5a723efd7a7733ad9cedad9ad6bbb46f60a72a5d3fdcc7c3f36f5b3eb7ed8c6c44e695381f350e9d0e5dbbad97066d34af66ed8d9f10f14ce30d9d9e7963a4e}
\pessHexLine{fb6bb1a7785f25b28ce204851a705aa8ae234bb754f1f90c8f7c74581a28aa7ea7028d9bea3a82b86c35dfef1e68090f7187543fa297f7b5076aa913492c51216b579c9a4ec40317f0701661572f13997fec169bb6056f0f892c6df6f0bd6b6172d3c284fa01123dddc544f309155d1a66672367f55a5203a29363e819daa8135f5698665de976440feeae8281da20db4ca8ede1764da8865afa3da181e06aa3}
\pessHexLine{fd580947439aaee20cdf27a48e99a30e53986b5b41c038dd9b3475ae979482dc0605e92430de82973739a73b9cbd438250667842c2c03f9422c5edfc9b5b90c3225e885c349036275c0222ea2b11cc7b608316e28282b7c3b847d7bf1eee39b9e2ce891b22ed411fee5232b7b972b6d1aed7a1e088714809d93db7f2ef30e75bc2a03e2afe12645b0c256db0e507e0debd71a4a2ea5b0f04ea3528221269adaf}
\pessHexLine{72d5e8cfffdd6b419d6d309f508ebd31698fce6dab733408f5276daedfbcf6fd2c8240b41fb5086081d707664710095ea7835df849c8d40dd7b00f0e86b5338e69f84875e17708329fa240a9c5e1643d7ec8c722498f2c63995026afd39a255d5e7bc998eacc3960c4bdfbd8a341194f0f594cff7234a6c687dd63a8eba18c20f923272f0bb718481acc1b4273cdd07386ae8b7693434c8d41297722337ade36}
\pessHexLine{b033db7666d4556c1e1b46bb77e086347c8facb17792992edcb726130e065234b55160b2b39db252b2dc802cc75665fe0a65129132899e2d5bd3541430ff3b704c32b7a1333a88d39d767cc30931c893a4b7f6acde7d955e13ec65af600dc5fca039430d09866aedb9e08536e7eb1ffe2e79d22ef9d38677f0ed6839525fd66cbba32faa8aca38f6ddd770a4af766b7ef43d6dd6c04ff6f59c850b18ff0c668d}
\pessHexLine{54bdfeb5aed6ed5d1062d6425915991e56e23b0b485333d8cdea5ef7eaf505ddab939b1c7689c75b5e82948b5876f775c492e6715071be77b8ca03b68894f68b1bacf5806f103f51212e9a56f277e58b04e81fcc6c4984b6b63eeaf3dd8f08a2dc7259f32f9f7ca50cafabc406f0806887061546ef14637a4190db52e30e07b80b1b37229313c77c47527bf7bd4a395084ce65ec7c3e542c1a77bb63b5b83351}
\pessHexLine{b347061b43826e10bb43cd4db0b3d765f05b9191d8e7cd4aae05a4fa69cff8a4de15058ef797760d737b2ad7b5b5098e997bd40307bdf1981d773e018c8f9aec1dd66b2129cfee6bbaf373e34dcb4a4a0e69d32de9defdee030f27ca3ab73577097eef6de96eafe243ed32621fdd85ecfb24836eb7b6abfe1cadc54942f74d522cdc4f439ae1e4b4979ebeff413f409e3bbd7daadbdcc32f94c81033b7338227}
\pessHexLine{309608ae35f711236bdc8e815b98e196712e2ea18c91cef5157b3950b1183494ba4df482e7aa27c409b1246fe08fa8ca53e301e0571ac6ec77a779bc807333fa6643aaa572a7087805931791f41de07bc4a370d0c930eb45623c99e1c19447bb51c72d9d6e8c086e33792888cebb34a9dbf0ee50a40a863e8e69f56329ace3bdbd1b48f1360032c67edb140535a19788ec8d6cb99f61a9662ade2cb8b103c74c}
\pessHexLine{367a430aca6ece61755983653966bd64a6a990504e5ee9850768c3fbaeac529719c8f9c0f1fac9a2f17e81a5ce8745b8ce30fe7fe9c860f4b6b63010bc6f4005fd5e875e80823158cebc37aaa498ed67dd3a9cff02bdf56e40c3c1e06891c57e4a26f66e3fd11829e6eb0bcd1b9a6587acb59f598e4cbbdbf9ec9ed9cfeeabb4fbe4fe017e5f0f0017833ebad12cce539ca640cc40dc2d60468bde09cb149251}
\pessHexLine{8f467de28c3086f5a80d68b780d9899e7f2728d30d21f90b3a42e6d3b6c1ec66efcb5465e9a1eecc8934c51e0c30309a3cf08c87799f60744218662c9bd162a727d919e15070f1a5e1b6a7a78e788d250d4839703ba0012f9383ff7bc4ff00504b0304140000000800000021006a0324ac730a00004d26000025000000757073747265616d2f504553532f5175616e74756d5072657061726174696f6e2e6c65}
\pessHexLine{616ecd5a4b8fdcc611bef357549043488b3b921639adb2466445420c08f046f20a021613a287d333439b8f119b9c9d5dcb80e11841724d10f86820c821f905b927ff647f49aaaa9bcde66b77b511041930346c56d7e3abea7a34372b96752a3d6f5b2fd2248624db166505274f5fbe9cfdae167955678fb36d9aac92585449918fd13141552fe5f3422c937ced79bf3e93fb6da1e41c0cb99231eff6ee1ffccc}
\pessHexLine{fb399c94722b4a66087152c67552a910e222ffaa5e8b4a2ea194ab546fc175912f41c4552d5210ae2e108b34559ef7e5463a1ba056c8607101152ecb3d6eeced523243bb925841a26029cb6487f4abb2c83c913772b68e82759e54a2bc0801958424dfc95249a3145ccab2385808859cb61ba124acd2643b638d925c5565ad554a1355917995c055540ca181622bb500855aa27e7152a5178f6051541b96a42a}
\pessHexLine{44c22331f4e42874dfe870bf28459c4a460199d73992895222698116cdbc83fb9e978b4caaad8865c7a30efc9e877a202631feb384cf92f517ac56512afd623406bc9d2813b140d9dfbc8623f8f2622b3ff916ce9e2579853fe1f59cfc7c008f6195207612cdcfa5285b20cf13b451bb06552d53b125fb942c771a71a1d8e6589695162a6780d6683c6b34f1547302df8a0f5cf170be91a5f400aae2398b7efa}
\pessHexLine{a64e7648fa923085d770f5e73f5c7dffe3d9d50fdfcf9b35a4363a4815355a1dc1d59fbe831d9c87f81aacb27e97ef2ee8af9c07706ca9f1d1f3281a448e7e388227857c56e7e03746bcc6ed2b5c88e0f8d356c33ffea5f91dc0d1318abffae99f44754a54a7b38ebcab9ffee5bada30c6a5228f8b6c5b57ecaba55c35e18bc251114701e7610abce3bed499bac8b271d88ef1fc3162e892b26004e869237612}
\pessHexLine{369ad570973fc69fc11d7d711e304f859948e099c7bc031badd298dd4b8947bebab89da1ae2c4a2c8081027ee38e69935b731f41b94af52978ba97718d1b4f39656052cae11587f3504b7a24d7bc7a0fcea94a8199e55577f576aaeb93e9bf1af15104516058fba713ef3d0f8d2c4a9935d11689ed36bd18c49cef9c483672e644e78e4ed04e47fe98fb354fc379d78ad4cb53613e10495634c4d789d46c5bc1}
\pessHexLine{aec84c281535502c6f9449e4d6427ed8d90373fd01c14c8334e5399c999548c9741582fb340751c106c9d88951562ca358285af224869f4d0d149954a54cbda3da5416698afa57e7c5c132c964ae3015e3ab5417f5b65e4d066fc382da00f005daaaf3189e9e0e0c98b5fffb237c561469108c2d6a1750b2db53b24b56b09f1dea9323f0e743f804a1f0f147082b912a19c03d4e057ebf11c1c39b61c525ed7d}
\pessHexLine{de49e2589b9603d61449475aa6142f77e1607438d0e908e1b5a47d29366408d36824035e36dcfdcd25570a5447ee677951662fdfc025d6ad7fc0439df7fc9ae2863313e2c69b8e1c0d06869048e450078cdfe4fb1dbdd770de82d5e10dac0ee1d865556bdf918466e190170e7b278062c7bfce190d5001fc1e0e1b6e97c8eb120fd543a700d169c9ea34c260cdc0d764015c86165b5a8a307edb154d9e7f3567}
\pessHexLine{06bd7334ad53a4ded4d47e6d2e711ff664316fc7a28e96dccd140c20831e18d5a7010c1c9b75518422c73c7536ea9d907747aa5e985f62d9aca1f5a1953a0d12011415ab1752a4bdc5163a449fa6810686c8541a72c94660daca2549c366b1c892aad3bf25b93d2addb4d266f67e7ae198a16e6d1ff6cf0d1dc7a073762673513f89d92474c03cfcde7bd1160d0d3ed2cb7d057bcad3182f52e16eee76b17b43}
\pessHexLine{c516d4a9b9697ed43bad911b2d95b248936742d04f9c51020e3512b359a0f60b96856b6f35312a6e1ca125ae48249ab02e1f976b1cc28ae56ca574b9685b291d365d4343e41f324a33661cc937112910a203fe5aca651dcbcf2bd9c6cda859f3a64b5bb186b4ff160a2aac5a1f5e41ae8f4f0a6ab6f2ca96409cf2d0e33831ae122c94669c417df4a8890d664963df52eeefaf52b1c699748d739f2c6f553065}
\pessHexLine{79e7983689df198a6c259d6a1779c337b84c9388c6bc13d706280cc47182dec130e4a95c5514bcc30d36a4057ada2687f5c692dbd4656706fbdc9e96a95cd03fa598643a6381081c766e10e5721de1ffd6f18628c3660a33e22f4615ab1d5ece7137364d1f7afd9f7ebf805f3dfad4cdd2fd68be3192e12499a18aba1b9d333b9b6cb5010a73ebb805f1476301e9a84d688f267a885671139522788156fdb6c8}
\pessHexLine{66c9c056f8f656c367e3af7823f2b56c67f8412aaf27f37bb3a76155e7ab225d36cbb6cf30056ca6ea0c9b3bec18e82984d1655d21f52c81044a56fc9e731fcf8ead017bd8ecbd5e5577792e10e9796fbe9e6a30f5f93065a5ee9495ba5b564c9dbca6f05c9f8f6ff6ff78676244536c53cfd61ecd898e4096cd78f9213a02ccd294c1108a61ced46d00cffd93aa62cd58a10a774ff57edc8c083ae98fabe78f}
\pessHexLine{0e4f0ff4901307b62bbf76c68aef3013c5efd8090d92c9d9b877c39ea173e70ef2ec37324e96f4f3e91bbe7ba4e2fab5ac305a09e4c0b9f743e5c8e40b6332fe8b5ab1d10fb5b10f5adf3553b5cba93fcbdb734544e8a41d37837b0b8236c95085a4d4bc15804f91be0cb07aea47c3cc1d6434237add70e90df0faf6d9cee847d87cd0653377264ad2d538762c745b0dfab69aeea2b0f29125155f9fab8adb14}
\pessHexLine{c28ec84e98df94dd2d9e66501f4174870f8ce901fe6aadb6cc292d38b7f613a238505b85f60cb12aea32962ff46607fc062d939f3b64bd9b1306d146296d5a5c44a6954605d80e5cfccfbf0df45605c61fdb4d9d714dcdbd8ecc7a4aabe37ea9403fa88b1c9151c9a5f906e15ef487da615bcd8fbf04e88e873dd500daf28b8841e47eba18dc4531c3499c4f3581869a493bd763c110fa538d3ed106c1e022ab}
\pessHexLine{d8f5cf08130e2eddda1be00976375e1d4ff0b6a5f974d6b918b4b76466be6f6e8e35f14488865de3f1e57085a2c2341abd2b44f07d1ad56fd21813fd777f87e6251c400faac8e8c81d1e8def4dab1712dc8ef8aeb41eb05a8abb4892067e6984f5d1a3cf194bfab4853ef9dcf9ccd54c1b6f4d144bfc65f69cd88536c2dea2f2e5d7fc1b37f197382a2a4e3a1fbbca67555ca9d7053909b095966bba2ef7057d}
\pessHexLine{db7198dc90e23251c51bccaeed7c3d6b2ca4af31dc16e25acf56fe506301d524adf5f8b677d80c89058548f8f03f4b932d6345d7ce4344a4f9c2701720e26249dfa49ed307cadbe341bb66946353dd6a9c1336a8edc037a7da32964ef0d120c635a6f349f68956e2ea87bfb17a7d65189607c4ffac817dce6b39dcc31a497207dcf0d53d24b758867def848e2f4268f9dabc6a50a5fe836eceef02ae80c56db0}
\pessHexLine{3579a8f94cd422860cd08a85ee2bc60816e08f2df3d8d2e44e9de04809ed3163d0a083b0bd83fe5a8db8e8ada9fe92ce9fa33bdfd6551dc752d1a7e9a258754ad2c01d91d152bd238ce0e73a2eae4769e8fdc04d6d4db75bf257d74e266406b9c5caa435c4206f8f3a4bc220d353d95bb61bdf279bf6f68a92e4408bb01742216e990f2f680d51e8ba28e6bf7b7016f204137cff74cd1de9d7740196cc9d4c9c}
\pessHexLine{f711ff19c500ea515867fc77066e34b789d01cc75b61a9bba58184f900e0294a830eabd3c177f0f1f1fd59da4fefb70d9c0f602c898ab856fc9f363af5e923328f8ee97b31cfa9ad1f9179c37c99ca7c8db3b263e6848986f0187e89edde3b1cc0b164366d006afb088a0ce745fd1979ea8f89fe07504b030414000000080000002100a2170fd8cf070000e61c00001d000000757073747265616d2f50455353}
\pessHexLine{2f5175616e74756d5146542e6c65616ed5594b8fdc4410befb5714e29099c43b208e814110b42bad4460491629ca6ab1bc76cfda831f33ddb6334314293c84c80d8110272484f80f0871e3a7ec2fa1aa1f76b7ed996c2282c461b576777575bdeb2b4f5ec675c63c6f555f64690469be2a79052787f7efcf3ea9c3a2aaf313ce56210fabb42cf6518571cce2c30d8b6a49e9bd77c636ab52b073d087048bd4ce}
\pessHexLine{1b07af79afc3e1268c2a382a6b9e320e759156213e0958941c427e91563ce45b400e6995360c7292b3169e77a7ac12284a9e8759fa058b01e90a81877281c71820d33acc6091224306595ab090035bd7691366ac889898c169c2bcb4681817ac3b0db54066175ba81206cca8012b5e960b4805448c57e922451a25ea16d282683d11e60cd0449c095654d24c100a3cd85a6d0647529a83cb10450a57c87393e6}
\pessHexLine{8ad2d1d6d34ad27d21da4b326020b6055e2470b144435e2a9edec11b9e57e0dd621546cc71c52747a79e57ae580122c27f31dc492f3f5e31e45572a13634e5fbf92a43a52225cbd0df66e97083861396731bf45578913178fc006ec3e976c56e3e813354b3c2477870ee792871c9590e79284420f23a834984a457df7c358549834ff72bd2edc1141f8986b6af9efe06cd14e6f0418982b1cd8cdc7c7f0d11dc}
\pessHexLine{5434786e8e3ef2000486209445b68533daf1e1249dd12d019a37dbfa209fd93ac07f7e8f9d5a435905ab664426eabc2f30067390c6e8cfb4dac2a4065760bc1fb4d035dc5222cb577ad382de82b750ea49896196852bdc69a6330c4f237f12624c27c875e2f0d1069acb1b406fd666f91658ecf06d223010dd3b68d5984a1e9ab65702f0477076f5edf7864b2058b6f0db37d239638bca5de1e96532baa4451c}
\pessHexLine{e7a5de9cbbb6794e129eb7ca73922c2a8b4bfe3ebf6c7d84364a5cff9a1d7935ebbc592eeeb1307396c81e41cc16dd0af25f22c9398415de888cb12260ec56c988c38fafef72c3feb88bd97e001c8c04409ab7de205f0c42cdefd2c5b225c5a8b4f9f9b86174581fe39182b9112f8f5a063aa637a94bb792e63e7cc178a94eb62ce492a82fe8529e169754b70fb05e7353544b53527cac9754cbef94bc3890da}
\pessHexLine{cb62c81b5543522a3254d8eb2c6b03d8a69801d632e30da3b5266071502e0265f8d3ce23185a3f5c7df5f31946f879eb25a9d72421b2abef9e42e38339d739089fc67d6b0443ea7ada9eb1f3cd784e5698d67e6c53e1dadf7fb4193d1fab201d5327117395513e24a7e64f45aaa432a13a12282693c6ef3dbedecd2acc5e4a8ee39e245e5116115aa4ae6457c01484727117a94f941b317e0ea907f79cf8eceb}
\pessHexLine{9775e26df854b7e107f028619ce1b9aafc5046a6ba090d728a8b268e44607c797bbe27c84e6786cb5d244d4eed56b79625f5276c741fb187981db01e551c5bfaa390c7d88555a37b78b78c614d11abaa787f050542392754cc66628db06aad4bf7d5977ffdfda72c30aaff6aac345ba8ff2784149aae8e59cba30d77208734f56ed676438e9e27469b1d8bbac09480cfdd52b5f3a46f45a2d3c2cfc715c3e033}
\pessHexLine{09fcc2fab4bd7a370d91bc322d6586a1929440fb748c17d54b7a8c0ecce8b85473620249f971a7f0fbe4361c49284b5c0d9f31c69fef918ed67281b5486bd6eb404eee1ab923dd6955d3b07ad2063a3377a5a52da895c452dec669dcddae6f9b4285b1b56099f27ca742bb916b8795c8932315022be8aff0a685f064230e708c08a25054d69100db3a75f41bb37c859011e79c1ea92a69339cb724f7c99bf28a}
\pessHexLine{5fa6f00eaca7549571f6c9e280e4b6a356da2130d3d40ec3da15d1f6b46b58a569ea3aa2a138de571abb90b7cc60197a67ecec37bb0e21e5ee24f5c17679bfd2fafdf4fddf3b5b09227608f21942db39bdee12459f09e4b1c9476135a3e5007b65c12ef10aaf032289ca0c2bb80866e2886e26f9e1a4ae066f400482dbdda82e87e6c1982ec1e5b0496baebae6192cd1a18a898ae2a96acea358462afe1851c7}
\pessHexLine{515d9029bae0d2a3112ee8ad2e78f416cd599435d6a649224d2101bf21e915304da2abdf0df7725ab20828c26e284f215185a82582e66d8dd87bb58bb6e049af684b5c34a8a5aee15438ef6b5ae3f66edc4e2075e58bcc065df734e8f29c0f1783af4d463c44748b74735cc46ca3b32259130b14e8d9ef700fa1d012df70f897cf09bd2c670dc6d13bd2d952568b07d0e989a230aa51d55af6a60164a82701d5}
\pessHexLine{512d16ba872287a008ab0f50261f2823285930f311786608b497a35052b139326dabaf4a6354b18badb3a0c2174b114a3c7f17d245a72de550a1aaa5559e8994132942f5be1df8743ab405cb30371b58f65da0850ed4dbb5649f708bafed0a6300e2312a17cc5f4809ee7e463a736ef1c1711e979ecb6cf0a3f68341f3bb8e7b7668a5c524e9a5926e67d4ad64898f175b0a6b9ca6ddd055a3a0d5677a2a254b}
\pessHexLine{1af47ee42cae23765c31a324e5b77af2fb75c87ce019641409b89411db5d3a6e42d92c6568f74c3700642f683a63a7c9487cfc4ba6d3b28f9bcd0d6ebf5f9f5fa1e95ac4ddb79842e0d7b1598bc1dd755aee45e12bb3621fae6b00a1be0652cf9cf4078c36a5ebd19436df4b9f93f9c3fa3574c43ecbabb1ba6f7a77ccbe8e0b0693f57f68f8bda0778f1b3440f8774ddcc37aba59981f85d417c6116ca77edd}
\pessHexLine{3988d39c1502f7f1e87eb86772cc411f7d475ae84f0384eb833fc78103fc3728532330704757e9881d44b8a39076d43638744b874bb3171ff6229fecd541c4ae67a94f67b83b1da2803198f8c28dd2719bca90f958ce48ecc88a78f073d83f504b03041400000008000000210022e3a8e0b70800009c1e00002f000000757073747265616d2f504553532f5175616e74756d526f746174696f6e4465636f6d70}
\pessHexLine{6f736974696f6e2e6c65616ed559cd6eec4815defb290ab1c0cded76e8be23a4093740808b7425180d93bb00458d556d577717f8a753b6f3d3ca62349a05bc00acd0b0400296930dac619f87c893f09d72d9aeeab66f77eedc0d8b24aeaa53df3975feab92e6719508cfdb548b44464ca69b5c95ecd3d71717c1af2a9e9555fa8b9cc742bd562a573b54bfe4e53a918be03ce3c95d218be0622322c9939f5759}
\pessHexLine{54ca3c2b82b74aaef22c4f45a964149caba8e499e7fdf852dc6ef242cc99c12b84a6f7bc93c9b7bc6fb37356947c910856ae95101395979c96896d2252919961be048160cb84af58a285f4bcb79888459443c0426aaaaa10055382278c673120f84a665cddb128cf558ccf52146396e5a5c6e26a551103607b9c114c226e5956a50ba102f693bc5c83840eb12222996daab2608914f8649793e9c96c8c9f3903}
\pessHexLine{5b42c33e8173f3c48b12b9d9c86cc56259fc9e04573c9655c166272f03f626631bae4a1955095763b6152a671c9c6559c5907dcdaf0195b3cd9a17c22b804274b2bcd307223e054fa10699c9924e20cb35f40dadaabc2a650604bed92477accae43257697217789313cfcbb0a9d8f04838c6fecce8fa67b60e3d2fdf888c9d37329147400c60e4199155b5b5628173d17ef11be63ffe9b9db2a72fff3262feb5}
\pessHexLine{fefa82fdf7cff467e48cd8e999c798ef7f060305515e30b30f64df65d7c1944d58bd8673efaccdc6d8c90697a7ec051b829d8d8665fff58794fda7b507056f3073e01c9363680f1dea6432616fb54764f18d8cd6709e023ec711840800ecf117a2e423fa98f1041e351ad7b191e437423138b58e0c4306fe2d99e7468f4d3f213abd2160f02c7864ae44dac9e03f7ecd1e1f8655aa8fdf380e68fdc610d8e45b}
\pessHexLine{f3d7a3113bd3c4a4754b0d0f387f3bf267183d7e3d6af8b91631db872148e703102f86ccf960281c7bbe178bc9712ce006ce419eaf8a1946676c7107189d5fd6346cd885c555c8e33804063e8100aa3a877caaf23810b7257bf5831f9aa9466033abe52a90a99104b17a69ec376ea26bdc8a179637799856c9b8e3dbcc98c335d0980a95183b639976e3a25a38eb34b6d7e92c58df41a5599b2a5f921c0e9099}
\pessHexLine{b2a9de38046f686d0737132b8786c6329d83ea3fff42adc80457d06cbaa0da4305ca9fb8e683790325e06db6f5b5cd029992f5d6cf829229bc6a1f4a890350bb5b6c248bc11148937d289caf0faa395f97438c53d44597f965e7ca6e28e991a12a9126184d96ec84f994324bf65b6679bcba61977b3ed779610d63396a3d316f636503f6df63af580b5d23b3ba5e5ea334b7a4451757578825344deb4d807eab}
\pessHexLine{59cfda93d09a2decd31fff0a26d8edb7eb211804e946016304b7fa0e509652247148f166ceb52ee69dfa9a281b525f9b24f6d4e753f532921c50e27e28ff3fe92c4ba8a0a167aa8be7eb5b1e811f4f96133479680c648c220709d146dd486aff1a892148aee43647379a58cda453020927ac71fc5b6c8dda22b8e6461f9c06911944a3baa559475245d874ca6eb5aa5e602ffd3d03426d044d376c437083d538}
\pessHexLine{364623aa9ad87f82bd4f7ff8bb4956c3d1b3b7f5566f75ab450cd13449a7f27e5b6e1274b9a7daea0eb0390e318fbae996cb8e916c3335c8a9cc0cf464109a3f173ac2a5a5545554e2aea3f31979b91b4563c37a5c1f6ebe0f69b6b9b96b88bca70fbd167419e0495d40f475c4df36c55b3b90152075044cd896d233f9461fa2eee17a403ce69a7e4b89192a83ef725c27705fd942793df26c47bd7ca809ec67}
\pessHexLine{33e971342db2492efd3c46762a6b160a8b83bfd69f9fff698b1ff8e2dfd84b207ed404c81483999eb64f8428b056fa385b81a25552c7a08d51fb58ef5e5ab2f7d7761938a3019aeec417a7f1c0253c68e5085722d42946df93c3ab0ab748a17063dcb640607ecaee4988fb4e3d3a43b66dd0a2407b122622cc703b84d68352f16c07045de069771402fa1840d3ef9bc06f43085e8fd6715168da31236c78093a}
\pessHexLine{203dd155834803be53219d4b5ba12b747a766a830ffe0dfb51c700b94827d54113db21d408197635867471daf570185e5c9163006e6a094481ee1285e24a6b12d2cdddfcc22ef57ca3904e1b9cb471d6f917b6c294460aaf9789eebde78c977a37d188255a2ff6f4d53fd67cecd864cc7e14ea9966e2e9ab7fee17be8b3a8a6b0577e58cd1934195e016890fe491a47e9361ed9b8cae6e8553f5f45478cd934a}
\pessHexLine{3c2356bb62a6b3c87634145f14be5df9ea8827da5f764a5c5b1deb14a809ed383e3914ff6ea1b4504cae1cf22ded1ff9a204a7c628eb887e7465c747b311d6207a3bbf6dede0c3c517cb5627a119db299aeed47de9d30d8d9d9111a463f3b0c706da1c009ef640d7be5da5f5886a1b6715bd567547a5f0acb2659ec44691643ccfb92eb6fd2342c46ac931b29287be0dbfa3f939a2b00c395717d9f5092eeb7b}
\pessHexLine{709ace9bc33c3e04d3ae55ed44e96fa68e1345531dc57ae63549909c0a9a1853cfb252e76ac53e112bba6c6aa9c6e43814e8ed9350ed608868f4249358827d21f5ab50fd74ca645103c30a7cf7e1f506e9c009f17a4fe8beb41e11ea071e7ffc36beda37a036c0fd7d22fd20a46581e5ae7b1e349c4ce4445534547eac7e568ba6c9a95eee06e808f7d5a926b1fa47ddf799772f982098d2af59f3c7fa98cd5d}
\pessHexLine{bfa7278d585e8711cf22913c7df1390b21e4fc1b3cbc905ac6dff409a5e7c9c4a67ad613ca0e56cf434ac7bde4e45ccb6e064efe3b67839ed84735ec74f638f020a355a9f43b36c5887edc372ffa65aedfd595f67efacf41f7e65f084577414878478ffe12d44b792b62b612e6df1c1490702d5047f47f0174647040b740b670a161f8aed09921745e369172ff8c16fdde742b274e437a7f3025d9fbdc987a57}
\pessHexLine{57f411e83ffed09d1169ebb4d6c05e1bbf13a33dcf0676916a9b41fb59be39c0c882d9f47686fef03653d15ad106eeab4adcd5adb812f79d5df75a71250eb4e2776e43df8f72a0a127b33b7a3d500b0defdd3b8065f2e75c01dec360ddedf62843b9e4c640fb673ceefa4f27406aae8f922fe941695fd057ec88809c5b77189fb23d6c24974bcaf6ef0738d22f5bbb37a0e7c93dfd30d24e9f23a327b2f8887f}
\pessHexLine{3bfe0f504b03041400000008000000210067dcf9ddf00a0000f32c00002b000000757073747265616d2f504553532f5175616e74756d526f746174696f6e457865637574696f6e2e6c65616ec55a4b8f234911bed7af08c4a1ed99b2e7c19e66e91533b023b5c488617b0e3d1a3556b99cb613eae1a987dbbd2cd232a011dc104870427be100c76e8d0467b837ffa17f09119159559955e96abb7b565cecca57}
\pessHexLine{64c41791f1c8aa389d9591f0bc55398d6408325ea559012f3f3f3e1effb40c92a28cbf488ba09069f22311a6389a4b6ab4e6bf088a6524a7e3a749109de7321f1faf442883e8799984343d1fbfcae4224dd25814990cc7cfd23299e59ef78337628324c529687ab9e0f99ef760f41defbbf0f9468465216690692672089219cc642c921c9b2399ccc44ae04f524052c602890711882c4b33cf7bb514509ca510}
\pessHexLine{6c04ae0b0b989e43982661260a1e184dcf47341e07c494c8c7802b6406c16cc64242149cf99e4cd622cb850f624334e220cf6195895c646b66c9679656222bca6cca3d3065f160994633c066904d659105d939d25a9545ee834cc2a89cc9640139ca85dc21ff41b28850d233592c41e096cc6b91a511646221f34264636ff4c0f3922016f92a0885534b0a3186304560200ff16f06cfe4e227c86250a459ae06}
\pessHexLine{fab45b0d3e8d57919c23a466e73171fc82f5083ca12867e2c76940e290de46f03c887201a89394442b500b9940adbcaeb5f829145969cf9071b09009620427f5b431a0bc092a0c392b8b601ad192b91a16300836328727f02c4da3210caefe85cfd7bffd2b3eaef9e91dfce72ff437b45af0e4d0039073e0d5b873a2e99d0052588320d655cf6beef11c1c44e999c8b633f064cb46a31f2299486cc647700f06}
\pessHexLine{5f2026e35c26a01722a3bcb963c0f3707d9a89587336116f27d3280d7fb10f08c80d54d8f12a96f790bb01066adb30cd0d7eeec17afc084664a428ae925a2f55838f7dbd1cc01ad52befc336aa8f91a1433c8fb83c0c723a9eb4f0fb9f7e0639ba143c34d139bc51ccfa9582aa87d7bedacc67a9c773b23642846c4af173fdfe4f999895a138a2e5c4fd242e23fd9488850f9526b80755daf4e0a1fbf9249d13}
\pessHexLine{dfadce23451cd7138d536c04513459a4b83f04ab1572fc324b6763b12958908ccf43a538e67892a4597cfcb6cf72aa1dab992dd00fc1b48e9fc1e31d60dc0e560b287b6f868c256ef55b00eabe3660bafbc8471e84027f959e4dd0db9e768c993deabe86bc0a64f68217b64d9a40aa47d7353ed9596550f5e9211596c99cbc74b5404fe461666c2229b6c8e2dcb754e84365d893fced0403c60455828fb5bc5d}
\pessHexLine{31bf1459da16b3eba94c691ed2f9344470a978eb21e932805c3a60feeffbfd5c8685372e66bccd3e227a1f4786db39779c16d555998feee5fd1d0ee16653eeb80ceda76aad21187e7d9654abda1cb537c984dd96b1e133caa9354e6d1cd73b54bd6413e62c6a9b54d489b1a6e8ae2ead236bda914587dc91394a6d199f3a5c9036039dcfdc29740c46e48c9c47cf79e2185fe28c5008832414916f9e8baeb122}
\pessHexLine{a83d1c96b09bad9618bc3a068a03d4df0985bb1beb6d4cd2e0cf8c644c779e1724b06ee5c98c5a3d2a9cc9f95c640261dce63c6f3cd5dbfd670b1a7dc49d69c2a83e4f7cde291cddb7f3975113aff40c8affbbb9671f1cfe7a19ac052cafdffd1aa5ba65ce328451571a0d581f01124013d8010e2b19ec650b7b5dbbd4d0582eb0e52bd86a3889218b51364616d300f58e80da3b39ab11b23873acb47133a1d9}
\pessHexLine{414626b517843ba36261112eb1b812eddc6a82bb77ba0e61e259a47b0ea8365bb2469fa1f6c1913834564b9bdc94e27581aa01ed3f5706308d03e3e6bfff79ab6cf0fafd1fc0656d5b32bf3abdd35b2a9105caabe4e18acf908fdba8e3c35659b45dcc963934f2b68c414be8ce6ddb166258093f923e9da97035dd61753d79b19900df0c1cef4ec3dc98479eb70e32c965e72f4f50ee57e72b71ef57f0e6b94c}
\pessHexLine{0a7c8493535775aaaf0de832c115414f10993f1ab1e15855d327142078ded0d5a9cad97999c0660a879f5161bb99e271e4c276d0ceff70e811931fd0930f6c68431fea0ed2fe70381c3f665455dd7b6b228f9a00d9c8bebdacd80500664b5130e0b4129dd80e60ba90889b22426b09f3c378b242bf31a1960fce6eae2639d1c0e15c143c8a3b2f32b60300494cc006969bda9dd0d66609d500a751b321abf0d2}
\pessHexLine{ee2dd0466cb23345e97d03c35ddc4415cb7de0dc2e8d31f72c73bada5a7a5e1acbc2345714c3a5aa9eca64676539d4d4515d55aeb4fb076cd764d6841e572f0462a35c1ca7dc6f3325d52af78ac780afeaaebff93b423bbdfee61f2ec59064965e14e57ef5a80d682fedba2b5deda3994a0b6c444fb3459d69a25ebe05c21813f750f8b6ecded4b6caf1f7d2779dee3b0669cc7594efae6312c6d2716929b734}
\pessHexLine{947b83e215e915656c3d34467d549a74c1a440b86c23588f69024d5c755d6ab133e238b53a854019d347b157ccad2497d2bcab5d187d6bb6ecdcb4aebf7aecdc61d39cdddd29de5c7ffde7b5088b34db1274701c6dbb99b5a68e4a5d9559ee4485f2c50e253b89241dab51968cefb6daed56b4a5209644748b4f87e60d4fc3f404f32214bc8f253448d7e4f5f0d489f44c62c583c5ef5d5d483f52db1c46470d}
\pessHexLine{daed98ca20f0287fb65d9edf369753f5bee4e90af3808d8c39fba1b740ea0516e0866522e764579800d35b925c7e29f87553f5be28a6175fe95cbd42496662d3bc2ca297270ef014e91da2edd5079d7033568325b71fc2f5efff06571f707c1946694ef9fdf5efbe06741f5f71ec1c71ecfcaa9976178b7768804338414d1b3cc68201d9bad77f26d0316f4836ca6b9b62533b6ba3e054b1595f63748a2e7b3e}
\pessHexLine{f718f30d6eec63a45808a947d10aa6f984af8dd1ebd03f6adbca0d86e3220b92bcc6773334e814361dbe73463af4bf231de37cd2c5f534df0592ea3ed25ad10b4ab582b8ac4ef50efb74e7f7eed294d654576f4fd7b7d9515b6df7da497d3baddf3fb1f7ab849e6e9171e4d488ac46aa1f511a11f39895e93bd28df6e5dfdee9658d59191159622ce212154b520dfe24930b34b6019e1d6d37781428bfaf74d3}
\pessHexLine{2e7d2bc76dec4bd94eef345dbe0debcb9c8f5492687e9bc2647b6261477c4709338e843e470497e1d9dba1b0dba7d2a3b8b9fd21b0dd61ae9e33db36672fb3b653c98737bb4a502ffed7b238f7da2ea262c4b178a8e3d7ab652604a85b08628402530e427dbbc1a129643b2844f3f9c53c0a16a3487d3500676936dbf2b29fa6d0bbf6ab0bb8babce3ed850116db0f2051135875457569f5d51309566779a310}
\pessHexLine{d0917b843ccb04d769be83054293ab2a828050df9084a998cf652829785718f0cda115b41589895a32080ce1df51f80d9ad08bba08605345c5efc103f8e4a6c85be15a57be41b44292b80d85b4a67b2a8abab7f95a407f0af23213ab2053df6a3498d1b72010dca9b2d2a2cfac8f52980b16fcf615b4226c3b94fd5ee1ec20bccffcef55b4fcdff96ad5355a01aaa6d9e7ecb5d33a6d678ac40d258c7587dbc6}
\pessHexLine{a34a985b1caaa0bf37876a598bb9eea55e3f47aae6a91d40f3fd59f501133b36346bfa6a0d8ffe2ac2335ff8c6e76b73729c419dfed7df8e39fd804adc15b3571707f877d049d969f403436165eed8dde4ee571743d57969765ed6b32fcc9cfe82737adaae4eeaf5fa4b73daa59a76694eab28dece54f84581ee50b23679ffe0138e6638f3be0e6cb8d9f63200230f56734f0e9d01605d4d38d832e380a718ef}
\pessHexLine{1d0fbbe5544d8d7925c696faf7c25afdceb9ba8a3b2424ab65a97f2f912b63f56ff6dedb11dd0e90e6d0cc9b75c2411912a681f5b3caf65443ebb19b8a549c977cb5d5337ed03f81991a76d32b4eca6e6a3b6e06dab9577137317bb385b24a61f75da984be79ed41ffe28f0a59613bbd96fbf571d3ae4fe68564db64a2cddbd65b9dec49cd45970a5db3a0d0f6543c9166caea79020359ff87b1ff03504b0304}
\pessHexLine{14000000080000002100c3ffb58a490b00000024000026000000757073747265616d2f504553532f5175616e74756d5368696674436972637569742e6c65616eb55a4b8fdbc811bef3575490c3521e897e1ced9d20b35e1b0bc45ebf26971d28420fd91a764c3635cda64663ef0249b058ec310910e4b8404ec94f08724bfec9fc92545537c9a644c9b3f1e6604b6a5657d7e3ab4717a7acb2a69051b46ace0b}
\pessHexLine{95822a5795b1f0f2c99b37c9ab4668db944fabc628699e4b5137469652db03c45f0aabd6f2d5d3d32d9ae7c2e6853a4f3e17562448947ca6ec95aaf1e05f9ec9cdaaaae51cfc8e5aa656553a8aeece7e16fd1c1e57da9aaa28640625c92a0cacaa2b696a501a8406dc8dbb9485552e6a3993b555a52006f8bcb6a6616650a8da46d1692e011f4b588ba291a06ac8645a95747c86e4b602656b10a96d4401e74a}
\pessHexLine{0b738d1fb64ee0c906578b6ba8b48cd25d89ac11ba2edcb12b69dc2157ca48305214ea9dacc1e2d9c14ed6e151c4abcaa40d2a905548a62b0b5237a534c24a104511084c7288341f9c863a88682d8d5a2ae22a4dd958f7a4d1caa202097cee7554bc5c2d3ba98551362fa5253791f2225aaa0d729105bb99b4bf2029ce458dc7d049b06c0c8a1c6e9db5e21bb9549a3726d1ec6e146951ca7a25523900c89b5c}
\pessHexLine{2ded63b7258aaa95d450a7f891c167eae2c58ad4ae4ced1ef82d27257a78a952a7965f7c69e44a98c1d2172213a53019ec056efbe4c9269575fd6423d3c6416d8dfa88f342c2fb4b780837dffee51b38fb527e254d059773787f8a8ba7d72b7907979fa2a9f02b9cce09a13338190541e0e9f36bf67d83166ed21c17d8a1465e2024a549006da52b4d2e42cf910c995c06fbd960100b12016ebefb337cf5bcca}
\pessHexLine{e07282bf7fed3c0cb15b82fffc154e277085fe911180ad9ea13f847972d9a8353c3cc62580f7b8fcb4d1f8135da9610d1b0bc7bfc0cf786393fb70842ec62f0fa6fcff84b70082637d60cf6c744f219776811b69175a40913ab07e441c24eedfd84750636ef0d4465de43f82bc14ab85c8b24f06d40dd19b6511d0d465530c89524f04df20d9cac85a9ab5ac1715465021568e34723a7b9efcabd1cbaac8c093}
\pessHexLine{f192b9eab090d44db958992a5bd0af29ec5faea5e555f47639f5826e2d43bc6c2dbd0136748d4e86b841734fc14e2670874dcfdfe7cc43ac56989a067cf485e96ce154b190db217527a36484c40c9404edfa9abc4190c313020e1ba73772a5b45561486dc374e1788f803546cfc21b4bd96480567cb2c1271d99a59d886d3e6a3b0844a7381cf357c6abe50534194b4621e9035b5f70e051eac7a80b22320854}
\pessHexLine{cc6959c6c9599996a4e6986c55348d5e6c0952439c569944519f216f8807aa1ed095953aa02f1ee533a33b20410c6f1b6112d8c003c85ba2df1213780441875d483e6e6dc4e8563af36591d5b8901ad32e5629b2184637162e9b23d9d7a055c100c4c883b35eba393f4cd97a8e85ca918ec561da4a230acec838240f99af9e06da4dd96e098554c10f1d8cd35ce80b794b2bc423e098f4e8587431aaf2e9384c}
\pessHexLine{e7a3f2faf06945e2407ae098a1797ae413aa16446c58e8f727418938c9b2c718c9cf2b5da90c4ee61cd2545518272728a676bf5bc7c7319fed58e9096bbc64bfa12a37dfff0914feff7d1be19e6c0a4b5cdff5a9eefdf78e0a9877202fd44d9a2201bb8badd3e9cc4c17f47c90a8c26595fb9277ca516509346d97845d18c6141e3fc5ac8a69328365654062bec40eaa6a74862b5ad886b6702f3388313a89fa}
\pessHexLine{2c324cd99a26cec94a1a3e8507f01b283b5bedb107425c2d4127163b406c2e9104b96bdeabb0a3a925dc2360e8118b95c310d835201f9c8bb5845cdf63a18ee19eaf2b645b014d4d3b73dd63ea0c49e7bdd1cb20461ca75c144be6751785f44a0605a84dd43175cb995a2f0a2c90cb257d605583188fc6e655711aba47fb31d01ff89d4ea633ec31d975f3a178be72edbaf89379201e469f1aa294ad3fb03152}
\pessHexLine{1cc1fd496fe976a1b377b711f0f91dde1eb3c693c38e0aed40f29211fc068fc64e394f9562f75f8f30fff4519bc0d06c5c61fbc05f10ebdcce3bb3dc7cf7c7165544cd8913fdb670de9a42280661233418b681243691e057f413ba76c44bc10e77f9083761315aa0af71a773658d9dafed5458e0758097ab525e08178b2fb40cfbf5ddbbc90c79face9fbbebc11505836e4f035a077d3ac4977d58067d715bff}
\pessHexLine{46fa50fe16bbc09d4c5cf71926b972d2572a45c968a7e1a527b62d959e531b4088229b601ad9c6501c3b14b5b0edeaac87d5a4cfdfa17e8b42ea0b9b435cf63be381012e49604f751c84a90356481aa4c8ee664ab562fb2288771a69e588bfdccd70981e435925373704f53e538e361c4317ece93d0644236dc88e15465ab0987dd1731ef41a0ee9be5ddae6d6e587f820360e41e1a3e030d65a04a967ac97c1}
\pessHexLine{7fd3811e582e1bcd752421af2e3078282b706621b5a7a31de43c3ac07e2fc361d331efcc4b8dc2c3039531fa383ba1abb77d1c58c9d7455ae9eab8a32edd27a6c280302542eeab4ecc8573b2ef86c8d5dc19759d74504f85b714654a4cf5d6e5662e910b6c455c6ae6079c97db8a97b6ae40720c4d8ecd67be7569e70535b2e6a8f4bd4c37bcc1a655b927e9758aa13c2bc4b92c3092f9e2a8dd9c654ffe2426}
\pessHexLine{9817b10b2a077965982bfbc8a34830127b12b971cf92a5d2eeeade1225b6f20b8d63dcf22a83bc169ccb96080f67638682a1686f2546f9bded4cd0576ef2cf823df31a1358525f1aeba97a9d6ebefdc3e4e6f7fffaf73f3b54606e0349bf3ea04a87e077c806a1d6f655fbb651889056ddbeb7847b77574619c7958158c28654ea9f637c84b66fa1dc4e1bb6a31ff74d817a83fcdd1464a2f46f6946b99689bc}
\pessHexLine{a49e8c02d16f253efe1eb3eda45bcb19e3adfcba2ce1babdc83080df4eb738fa06c40da1f0be6730f20c9d94092b6868602537b278336220ec8e9d08a70a9929519cd2c3431585ecf4811ae340cc4af2dc02d30d4d84d8a79c67687294dcf759a587ec8a47797241022e9a9d981997855d54602af5c38a01ac7153a8574957c310d0ed008bc5b9fb21687700e98651e413d76fe24fb6f1cd0f7fa7aa78f3c33f}
\pessHexLine{ba54ed45eb2f9b5b8875361a8ad9cd788e49edcd046e7ef7b77d68d981ad0d2e1f01df2931e84ad2db798fd02da325c389613c9400cb800df0d88ed7a63b19a72b6d67746bc108a14e5ae9f57cd7e37d5564e7dfcee987db93f84760a2070551fad39e93617d8fb1fe9f5c3fdaae4d4761ce6e69c75627edc81e5269ac9b784bbe4753097257549a646168eb0cebd68c87f39adfb8801f76c35565b23d25c951}
\pessHexLine{92f62df16d0b931f9bbf7a7a9a54cbe7a2ae5fbac92996d8368d0f46cbdb2f831277f4095f68cb9da972c01eb5bd42d5e805d2d81cb96ff9dc80b8fb4d763f742ae110b94853d39379b74fd27b9d11015ae2ee88ad09f5ff5f104fb4f00275470c67df5b7234812441fdbabd40d31111f02b9d381f1fac6f49907ebc04c1b12ec3bc469c7d519589ca7c32e5e93dd0ed3a1af3824f6f250215e2c358e4cae028}
\pessHexLine{d7d1c778d0f92f10ddf10c3ab39df06ba7e5fb935e7081e6637623986ac671702cac07117b0b058885cb3fc12bb529a79c72e78525a631cc3ddbcdf2aced2a5a41dc849d12dc9e54c4ef6a7fdae9c2d9dec43f87a3a3ddabe7d1119b34dc3662dec9bc7da540eeed5f71d26b54b2827be95c3516b58335768598ad9bba7feb57062f1f3d100657fbd010b7bbdaefbc32b9bec5357e60efcbf106895a0f6e3999}
\pessHexLine{f8855709aeb1651d8c3b5c40871cf7cef611e052673be3fec1825645d0927cc01b2eec7fc20e2050bbed6cf6342753d86ae9a6fb227a50d44ff3f6d579295253cdfa215c5a35da3e62947010b59d6f4f813769592c6977d95f56f7c3676c8ab5e3f8708a75847dce709235f4eac88c2c186f956a6311daa03204b7b2d7a0ab2b8a10fad30c5bb15efddf66046feb2981f4b69d715ee111d97ecddaa33e1417fb}
\pessHexLine{428127237dd04ce131cfdf36894683bfb91c22eaf6b112349074803970c020431b7a87bb4dc1c7fe4a1a4d13064264e8191e548fe60a029bab3d41d87606c3f08d220cc1fd7f82f15f504b030414000000080000002100d0856c83910800007b1b000027000000757073747265616d2f504553532f5175616e74756d536f75726365436972637569742e6c65616ebd59cd6ee4c611bef3292ac8211c7bc4b516}
\pessHexLine{39ad232319799418d838b2b502040b0ad14336675a22bb67bac9d18c62034e1004ce2d0860e414f81220c9232c724bee7e083d49aa7f4836391c69571b040bec0ec9aaeafaf9eaafb7106995d3205856b39c25c08aa590259c4ecfcea2cf2ac2cbaaf80549494164fa00c96727af86be9e884a322aa76b9257a4648207c14f2fe9662914bd0247af6862bf3c3bf841f04378b5a0b024694a5350c89d50200a08}
\pessHexLine{07baa14955e2dba5a44b228d34a8382b89dc0681e672e4954222c6a1d4afaa24a14a218f10193005625612c69160b60502392ba92439aab0aa28475e9105b5b10a3291e7e2d6d26a61c9822637f898085e4afc863fcb5b7190b2827285daa0a05c9094ca083e29552069965bd3f4c128005f0849ad28c1afabb9b5c14867cab76b0c5c94a85f2629f5e50849929c46c647f6a81f299445b38c258c726491ac5c}
\pessHexLine{14b444b7129e42f3212072c64a89ae3a2874b82b052e34805aa09fb61cd552a885a4053a083d6274a1f89ca1bfd0c25245c1c1b320e0a4a06a49d0597efccf8cef8f994c2a56068158529491e03f294cd8fc574b747329a4b21f1ccfcf8a65ce5041eb06f772bad1019b9a607baf4f0d229ad71d39a71e20fa8845501d187791a4ac3040bc2a6668b406034fe9066e99a46a8c0f495ea58ccf4d7404a7073437}
\pessHexLine{464342143a1c0d4fa9e399b05241b8821770fffb6f47f61f7871042c83151cc1a116c1e103a0b9a2f02929a35ccc9f6b8603381cc1fb701804488148285a797103a28ee4e7f06bef4c2ddd62fce3867aa54f9e6d03c0bf62adab8205325a457ef2e147a0301de1b21132ee4b18c3e2ca7a69c2b8c687a473a6302da04d04040e573aa9db5c60293a87955bd0e8369ed4294e957115173c11c5b22ac92ca7d038}
\pessHexLine{ee9c334c80a263e1b94d60084f1074e18e7523a43942e324b5878408c663c1e712c221df69fab0b2c734923d078e463ddf3b95e23b2a85af171e095da55710ded012c20f90669fae2338328c0059c52186a38f20fc9c923c522b2c88031ce6bcdf8dee7ffbaf7fbf6e0299e331543f3d662bd22ec89ac2e20ee5504fb51e6cb45e884794885f23ba29416679c37c835ca1d677a3f57dd44608296c3c4bbb0cbb}
\pessHexLine{27d756199fe8b337e6c1c052f07c0b9728610cf77ff813da31061a317eadabdd9a467415b32cbb0a1a562d2759103ea7f05090cd014f3029a491da16056cb5bf628dba5bb85cdc8c7b8719b05cb5aaf821ee27ac5723ea30b7a207a28aa9e8da21fc9c722a5912046b2cea26917e7381825e6d97f4bdafe0128d29f1275c5cc1e5c73461a92699aef0d966b35f14b1db60694785b0ec99e435b9e4f751bfd579}
\pessHexLine{ed4df7182c8a7b92da0a40079c7b897c817e24f87c8121fdb331db8663a15fde7ff3356cc6708c7272ba89383af56ca5e93723b8ffe3df747df44ac205fce72f301122774520c46e51bea45909e7a348eb0261abeb4bd30eb1672e8897e42e72f12db64513b738cbc97c576393ff2fcccfc445cba96d286dee6b220d8d26b993ba52b48ab92aa149c790116c01a39ac580119bc4267ade69114993235e86485b}
\pessHexLine{cb75832a1770ffdd3fd06db3fbeffee9a0531f1893e532df1a301afa99a1c7c72fede178a451b097ea774d5ef88ae293af736db297c28d8a77eed17617a4bc322fea84599cbb675367bec406523d4115cdd5d6aeb752c1fea61becfa1acf737982479d47a57889c30c91d355c5d6514196b6f06f5ac0384cc79914455cd50deb7f0697774b0d435e67ddb9c1fa30debc2eb4833a94181dc27b083b83bed04c61}
\pessHexLine{6595d2972ed9ed04a867a1d0d0d6e5cbf0d48170b56f30fffc441dd2cf2faf7b12f4dc222f71486a02d939ac898f39142b25c59177a06cba328c45f353fa8516bbc21ab95bce6c67386ea7699cf2a6c8fac52f458aa5bc8e19841323efaf7540f6b4959ac1d62edc682cdea54142ceb0786576026f02a0600a1390fe90b2ab533c13159af9b0661657d70ff5bc173b501bb05feb73edf0e76ab0a58abda5c369}
\pessHexLine{646923332b42887d44cb8d71de1eed77b6dfa4dec8d78f8d8bbd8ed174a8ee2837da67ece087d6be51bb4eb85d53957a4772cb262e99333263b91e8b9b85d34037df3a02a34e6ad94c57ed06daf3871b49dfc429bbbed4b170e3ea6e5570aa879feb641e70a166aed35ca7e88ef8f170958ccd9f7077ae5e8daedeb8b9d56dac5d5decf163338b8c0712620cfb2bd8d8989cb2758cb36451e531e36b371f4d4d}
\pessHexLine{49613a05f49e67fd8621a36b8af8229dd5d4dc12d85fee5a417fd77bfe4e04e30e67ec2e2d1ead2421efae1e8eaf86632fb6232faeeeaee404aba68b6fd851e158a414f8681f1c64d5e4d18388f0cf01dec1c7ce718dd5e33db06e47d48c6d9a8b085195582174cee8a186e9db1561bd6d920c332aad927603750b7d82070ec5c14a7b72009c32fd12636b815e32a2c3daddef12ab378d561daeb750eb69911d}
\pessHexLine{0da4fe1e4cbb281ee3d1a5be37ca30862e6274830c09c3607285539c5d68725c41e076211475f0d62f6f8982eb0a3f6078d7347d3ca31292e76a275c835ec41d0155834f5a1da2ba211c2186dfc79e76ffcddfdf8a1feb0795cac5d88a795b113a014e17443d8dbb20f2a6e5364d0eeba7b7ca3907717da765748d073f9a516ba905b5efb4ecee3b5d939b85742236fe3d6e3b5f7dff7a602ffdfe756f31c517}
\pessHexLine{6dfb349797a92db376f4a994bd195d907c8d95fb402242a4b2db6b7bbf491b05f6eca433b1e94e7029ea860ada94ffd64de0ee852d07ef3ad1ddb413ddce7577e42b8ff622f133087f8ca3f4c44dd5feb4d7531e872c896e289f6644df13faf4496f08e80dbbe6ead5d91051f3742a45c6d0b7bd8f28fcac2ab44c2c4d93fe027b1d742e787a9a0c37f1075d577bc2f6f39db9d90396dd14fcab8d8470eff27d}
\pessHexLine{8630916c4dcdb57b86b442b23b44620f585e443af9e3c890e14931d93f8f0e466b54d772d45597e33df8b8fad099bd77768d3d59c373c0238da2667e7788683bfe9fe3e31e9f0d83b0336b1a9b1f982d77e74abd7ff6aaa47eb5ffff49fe0b504b030414000000080000002100e973e313e6040000270f000025000000757073747265616d2f504553532f5175616e74756d53746174654d65747269632e6c65}
\pessHexLine{616ead57dd6eeb4410bef7530ce282e42871692f811ed1838a84d48aa236a25214ac8dbda99763efbafb77127190104248dc212e78029eac4fc2ecae1d3b7692d30a6e5a7bbdf3cdcc37dfce4e4a91998246516596054b819595901a6e2e6f6fe3ef0ce1da943792564412cd043fb2eb524a217bdfaf89ce0bb68c2f3829368aa9f81bcea9bc91e832d5b71549697cc3aecea2e8cb395d5742d105d4008aa6de}
\pessHexLine{5f7432fd28fa18ee720a558e102929e0d2a405cb28e150522d71b3e0a071035dd3d4689ac18a71a629284df0af4524215514dde54cc152b2ec81029a73cd568caada92a41ade08c9a725510abd9798134b15bc633a6fd2f84401c6ca852c6398a10722375049aaa8b49e1c203c036a11795a49f163c80052c1b524e19948eafcf18858c20ab22c28ac84f4219042529239406131857ce3229d5247aafb2e242d}
\pessHexLine{5d9e08649082902a42c6d1f4248a3829a97274ee54e4d6e57fed298a2251510e2ac57f19bc610fdf56142bea78f11f6a8b8bb22a909534a4b3a7fc912592f9b87fba87cfe06e53d1573fc3fc6bc6353ec2fd0263113c156565b4df96d1555d011859b4f031c1fd181fb765f44280a7df7e05c43c87ef91f2ab2ad6e2aa8233b051d4a41f70125780443d0ef09e7ef9bbf664f1117e40e373f0e5b40e76b98900}
\pessHexLine{e43b98effa8d6bb8843e2e708342e522cfc506e6016c02a8d0104d42aaaad84c3ce604bec2240bbaf6f6b7cebc090c391025d35d5680f17e16ca2c6164a0974343958129d831c65f2ff8f73a39978c5c15cff2426b9af671ddf5b7321cd670fe1ad1d7deedd6c9b09c9e8546ffa319a2342f0879d4db818a23ed4d1cb35e28e3b6fa5db79eea17f9461fe014b213fc2c28e5dc4bc73d3532c989a590ab20aa7d}
\pessHexLine{26415c8d997b6b4c83c6ba36939e7027308b9d8492ba77d06c024fbfff39d8b52da1d3252f18c7a387cd68ee376059387d80513fb8f104badfede2008119c3eec891a0018941932fa3d1c9f320b35ebb4376297a79060c62f4969ac3d1329ee6843fd0bd22324e44ede1190a0cf1936dd93a65c0f3b908e0823f4838f5cfe19e1895a4f2e777e6da02e394c8cb47c32c24908c63b529cbbad3e4743294edde16}
\pessHexLine{59df170e5abe4562ee51117fe185248aff7ca4b6e9b21578f4b5bf825cf6400b45e1d3ce21abe3687bec0be369f4d1e4e3cd77dab17c4bb36bd794fda75ee3e9b6e91aa27f7a5c510c5f89220bbdbd45c40f9e6cc08ea8a88e952993503cd7c800bba396029de56b7c4989c2bb3f2f31959a942f3e7f1dbaff3c2f170718c16afd7f8c3cfdf1cff1c6b39fc4aed9b0f1f40ab8d359f032b0fbe86c74dd528989}
\pessHexLine{265b76fdf938d47f7663dcd37d8e5d524db0fe2edcc7eb877bd18efff6dadc5976abbb716e49ab95547f8d0e7581b607a05ee95ac3b32474329dc205644c2216ca1255a9dd5449dc88ea674d3f2b4298f196c2e0f4b89d06c3981726589cbfdc4dc1b59fc162c089af61b053b2007384c666ccf0bc8d72e3e3c61a1b2fa953dc97db66cd366b81e5f7fd73eb28edafd9f7dee80c5e7546b1ba24438d73b333b2}
\pessHexLine{99e6449cf6043dbc19174034e4c6ef3824cb0675bc681ddae18cf81287f6390e6dc761651cf2a8df408252b7018e63fc75c09523a4b5b41fb6b41d4bbbb57476dddf63b17a34f8a3230b1841222e3074111d68187b3b48e7a40636da589dcbe3397666d7f1cef5df297f674f3b92ed97900fbb773ec300f01299264d1adb8a4611c51378e807d4bf504b0304140000000800000021000dfaebd8260a0000cc1d}
\pessHexLine{000027000000757073747265616d2f504553532f5175616e74756d556e69666f726d536f6c7665722e6c65616ead595f8fe446117ff7a768c44366c2ecdceda22074974bc85c6ea4486473e88238e5b4586dbb67dc8aedf6b6eddd9d0424a4a0e8c21320219e50104202245ef2c47b780fdf613f09bfaa6eff9959cfecdd255a69d6d3aeaeaeaa5ffdedc94dd2642a08ca26ca742c745e1a5b8bc78f9e3c99ff}
\pessHexLine{ac9145dde40f4d96e94a9be2a1b156c575a1aa6a8cfcb135918c34686b1d3f34456d4d16043f79a6ae4a53a933e1b7546001664170e7e87bc1f7c53ba229f4cad85ce844c94cc4ed69a232d985b23371a9eb541446a8ab18270b63654c027f982a91a85ad95c177ca4a8e2549132a2a914e88a6c236a10adf0be56421765538bd2944d264980b97824e334483632c1de7543bc6d5354bc0707eb955689589ac6}
\pessHexLine{6a658f64911cd597e6a852d2c6a99075adf2b276b29dbcf1a3606555950aab4a556be25ecd44559bb2d4c51ac45e0e5bd5e242663a9135589752db39f48f9d5921be845eea0aca549096f7b42a819be185d8e46506ad61109b83d52760649a9a54cbe4a5a89a38562aa90216ac6c11a9372444a624048016e0a46d52cdc9889a153656e5e05dc4ca7a0ba82b09991c26a654966d5609995925930d2c0fb3e26c}
\pessHexLine{27674062994215b5c8d99fa03e109405d894005dd7c0a29449426a9b4bd8d3acc89c30d81aea2ad8e1bd5a2406b015a61690a2d62b875e2971f86b9049e7eaa82a65ac446d65a2cc6a752f2002684a1e293c32a9b2de01d8e64d9679e413934b5dcc2054e2952b0197748acd020f34312f2af2c7ca915ab5ca9cc7562295178a058c94827f6e0a1c513104baa8199fc039db1158c7ce8b636de346d7cc2b3624}
\pessHexLine{5d511fd532829bc2540ac65df57ace83a33b4150c85c394d8761f87317264f382a820098408418ff12b1d0eb0f1822632bf7e25d55546a0170c682521c0aece0425acde27dfacd57e29ef87053aad77f2d9e2da1221ec5375f9d4142780a106f9c1ef005b1923afb291cf09ea0cfc90725590cc45371493a07425c2abd4e6b71ef01402984110fde12b9ac81987151f42b58b650b47c8ce7cae44a84f4ed6eb7}
\pessHexLine{370441a1d6c422da90c9ad11e6be882587bb78f3fe5b1c1561d1e4fd9eaac9fd860ac9aad3638ef5d0b09467948a8ec4a32b1537082c0e3b855820541304343e0a175d0e55055f8652c520a84970b240351700f0a6754059b05da4886e9a68faea56038518584ece3d3d2fbc2ea2e1774fcb96bddaa29eb8b5a9f8c17e0e2dcd381accdb23c2cf2d282342bae0cb9bace530690f6d17c2a9984437d66ec8ef18}
\pessHexLine{21ab1c64f4f2074d47bc870fb797e3fe43efd8bbb8e61049a56aa620e112c49ed5d14c5c7ffe7be1df9150787fd6b1f505851643d2702676573c2d0a4a10b419dbfb5548bed75815662a740eb9d7d198c9a4f547504db700bffee2ef3b2ed06a1fa7b258abc31e76733b363a9418068847ffcccadb1a0b2bbc1a484f4ca2e91850d33967e6509d3b5e44099f38640a1fc5dfc616d1b7b345f412b6b02ecc768c}
\pessHexLine{21c73d74600c5011a75163544dc9fdd93e134cb81bc11ba4faebcfff48d5a2747136492596af9fff465ccdc4d7ff766d0bc28ea86ee68d07e26ebb2ddabb2d1adde66118df320ace707b0789cb3d5722bd0ab662d13398a176f35b3c44fe81ccff89b266c629849ece86d5ef9c14f9ed9f50fa4ed5477829cecfc4a74f472ae2d33390000504eb86bfbc8b2a91109347e7f8eeaacb3b49e2ea05e055c9518e56}
\pessHexLine{0c28e7dc3149742fae7de8daa536fad1f874ad28f58b3e2fedab337e17e3fcbfcf20eb5336e347ef9b449c03ee85d369b7e04c9e8afffe593c9dbe6ad939164700f00f0420fddbcc7c4bfa1812ffc27182340bd87db395c437b4790fe9667e4c1f27df55bda99ac87398e7a545d8ec1ccb79d6071d4930bd29a9637463a3976b9fd82f52426662b886b63d09e9db30e513bc1c1a74f238ba9092d6184a3c5130}
\pessHexLine{e364f060a9aebff82b4b0688fe41c2f2e203ff74d2e78ede87faf471d897fa00def411cc62327317c903d764f3ee44f366349c3722edd3ed2d8e42fb411c6dc298da5c29d2a2cbb8e908de2ecfecf0488b4116a5698e26b5b02fc5318fa007ede1f3e039a58a73f166876c2c6d42c04c52a2bc8b378b9676492b8f78bc05682b6488b91f76276ed50f27d436d4da65880d449f7291e9d82c9660b3e0b51394a3}
\pessHexLine{5761d855c513d6e62f537147fc9039727c03df8955b5ddb8667607521a8447706d319565898cccdb431a993b6027c7fd61c7273f1e1cd7f9f3ec05d2c46e686d8591f383767a0e79ae0dbbbb861661c794b00348040b6ceaf237dd3680438369b852e70df2b6a6c76e3ce71166382f58853e8fa66e25fbfb026471be68d893be5b76fbf237b2367a49f2325e1e4de10125ad676794affc4cc62bf0b07b22aa68}
\pessHexLine{b91b466e4112100ee4c17a540d8263f0ee709ec0a1bddc2f9a2d6e9e7c5bbe481a1ed249475f03500174460af7c9e4beb0ab8c5fc534cf2f885aa7a061a15a2fd9ed9e42fc4d86624e3db9f03684ab016d7ba1aaed3d23a974605e9d8e5b73d001e62a8f947d21bbeee69f85cb05cf9f93f1daa8de6fd6ae657dd1f8de6a880f9a9fbb310442bae82dff70d7f2d61570d2670ead29875728d414871c5a743f90}
\pessHexLine{7adaafff43d51c8a3fec70d806eec6380434fabdbe09df3f3080da37d8620219d3a96fe1b2cc5d5e557c677369c4ca9a1ccd4f9d5ad3acd3c17d00930919990b05421dbb5b85e1dd23e29f229eb3c193f6de72723ae8cfda48e70a3e61c358972e4f653dcfccfa449c62603fc13090cb1283031a354df63e11bf141a329b1c7de44e330aa4fcfab063c562eb88ae4c90317a69c773111bf4958bd67655ec1c89}
\pessHexLine{72388dc9ef517e7e22295bdb792f49b8c3ebac2b2b83999b80e41b2017f756a4b62b00643aea0433c53ed1a9bd854398ca2af4b7b221dfca1232cb161bd46b5fc097fc85405bb252a77d7afbcc07df36c0a73357f8b907737bdc735fb5979d2d50a80028be75782f81f7b17fb3a0370c3516f8623225414eb9cff389512055ae65f71e3c88a2e7c632f7cec49e26bc7f212068353d9da22d9a743e8718c95664}
\pessHexLine{be74392fd46b6d9cc00a94782cdf0a8beb2fffb99889b7c319c9509a4ad7fa0280cd3ceb3aec38894941a22ee1c45445df0eafbffc57c051ea60edf2015c9cfa76d71077a7e8594fc1c1e17afb56f3e98cf27dc7d2b71b64b4c9b64da7bdf9bb2e1d31cc0d9f6bc28b4c17180d91899eed31453be821df156bfa1162eb670d99ad0d6dcfe9a6bbea7faae8eebc3f2ecca51f01e3031d02dffe1ee80f46a73a06}
\pessHexLine{7627f74f7652cf4e9bea73deb22938aff30f33dd25717b67ed6ed7b7f59b21ece2ac49f8870fbce66354350b7c9e151180c2a9d5cc87647b7f8fb5f863ac8efc924277e7edaf297c45de86adb7b16fe79c71dac81daf9afbfb725f226fed4c3a0490ca469b922945f46d5df42d6cba7cd8b9fa58bf05b1c23e684c544b5df8e04b1112f8a4a7257d2c962022b6b766ba1dbb38455e6996705bb752b92f2fc809}
\pessHexLine{74f355eab532456a321eb9010d001a2d40aee572598c629214d93b9d8df5f0ed667242da7cb8df22bb120f7c0dc6af67cfb8a16151ae7ff7b7c128730371ba1b99bc64ec4d77ae0ddbdc1304182e0efc28f47f504b030414000000080000002100b0f440cf22060000bf1400002a000000757073747265616d2f504553532f52616e6b5265636f76657279576f726450726f6772616d2e6c65616ec5584b6fdb}
\pessHexLine{4610bef3574c2e0e89ca8c6cc78e9d444153244103186a9004e9c150098a5c8984a55d66495a8fa4400f45d15e5bf4de7fd17b7f8a7f496776970f5112a5a4011ac0b1b4f3d86fde3b9e8a309f30cb4af2e1240e209e264266f0eaf99b37ee8b78cec24b21aef3e47b21c3e77316e4592cb8657d7dc5e68948d9008c58ca024db97778075ec4dc9f40e027592e5978287d7e0d92f9610786313f9cb2e990c934}
\pessHexLine{8a130822165c83cf43c8397b9ffb93c3599c7196a630f5e535932e1cdeb32cee4f599af801d3a85ea3bad72c10374c2e08d62b29c6d29f5a964818d72c6ffde184d568faf44d3ce62c5c114959e6898490e38d73d4fa8c25590427dd6eb741fb96f9321b323f4be1f8b44bff2c2b642320e3d47560cfe021dcfefca7031ffafad38f601339c56fefd03f42d221f41dfcae4566308b986416401a2f193cec411f}
\pessHexLine{be8223fcce78266396d2911675c5e805077b947388511e5d0cb66276a0f7040500e211444889dd1b747e0fba9045e88f2eb049cae09b38433da8a4ef6778adc675a5790fe16870d71e2e20f26f1488d88dd3cbec1188291bfb8ee35816aa12924d2b6b3d8a277c98c12e53ed88381452780cc7f003cc1c05d71e891c03ff10bed33eb6c9a4be83ced1e4cab133756deab8ea4ebb694a3355f1ffc4653c10210b}
\pessHexLine{5ff290cd41dd849a7b4a33ac39434371a77e5238b8f7048c87068ee38e59f60cba0eb966b8401d819f6268347e4cd8088f3e02179c915c8a15045725fa8e0eb5abf37f27d681d295a2e7150a035805268acbe8d69ca9416d0edd8a74ff6e435cc764b7f87f33a803e864772a428fbdf7c4c89b64684887e0748c7ea064261f3f9fb0a9378af9405716e9a00ce3bb734c578f2e3ec50345725152712ab8a21390}
\pessHexLine{3e9b93e92aa088c14d33868137d9b59e76267de0f1c71ab32f31ee539661ebb3dd40f034c30469e351ed0d6c31090db663843a922c8d080eba1e51dad7f401094740e518b2200e19d6df9e7a95e127dbd422a1bbbf5a6dd2512b4fca2618862dd79d3a70b2729d29fa2dbcab166fe7bbbfbf09adf0ce1c2c9f3de19ded090ff94e3fd5c3cd6e4699dc2e37a1f158c5fb7c1b1a243cf842ceba70e07c5f6721ef}
\pessHexLine{d93ecebad89ae5213552cf4c5796e6d8313ef0a20398c957153068ed17755dd5bca21ee261cbcbd73a4944d3ba8b6d70e6ecd356aa99d46c2db6529f160770fbcbef66c0906a33cc6cd5ccf4354a6ba5c97119f564a3451bac46ce653ac4a9530e2ddb2e6e2259c725bf6ccc1e3838803b05af06dbeba9ee747050b6dc3b756544df3e6feb9a284ac514547341f0c902aec8ba4ed162953d1d1cebe6831a11f4}
\pessHexLine{ea7a5a265cc159f268b3f54448b9083ccaef46c6749dce56da510bedd869d77bd2227bbf8576ba43ef598bec8316da795defc6da293db1917ab453feb855fe64a7fcfd56f9d39df267adf20f76ca9fb7ca5f187974adb76452e817082e2279c02edf76b040ffd05f9ebdcc306b87424c98cf2941bd493a846836289f78fb56dce3474f8cc45ad9114dc159a17f62d5a90bf43b8ce095ed8dfb193eaba8b5156d}
\pessHexLine{6d0e8bf22114cdf1e3bc7c75e301d116d581694e0d93e604ac71b6c0c7b3e9ae74478f0e8a3ee02709f6806fd08df818f1e2d1887edc6922577bc4d010d9fb8ed1442fc24ce6f45bb99c06a2cca903e3b77ffe86187720019155bd6155a0916f2c9fca718131138451b3d17dbeb9b04ef694219bdea21b1fa88b01e469ccc778e33a1436f7715296281aee73906b75fc04424a9aad9f3c80747436ec4f785808}
\pessHexLine{dcfefa53b90ff63be5d2d258b5d4c859568961069bfa55534a1ccbda814abe776a7aaead699f39108d4d12a92ba5d04cb865c139aa384d51c1672e80ca10e78b8ee4a222c869e5ecadb9adb15256ecb7bffd555b30cd8639f27153afea4acef46035ef9768865b93c49f51a7b9866b23a23e55912e1414892924f69a5b5bba580fd6ed29c0146ba011a4610dfb15d872d321291f181b35d8c1ea5eadb36ecb72}
\pessHexLine{fd3f6ed134504cddd6051391c6597c13678bfad2acfbd01e2bb2ae2dca168f4097079416ea64b002426134bd7f59d53cd66fd11862674580d7046c8599cabbf4026d86e817659c910b229f8fd9fa1f5b6a32ea51594b9acaa98a403d991b6d2acc1c73b73464b8f074b423d5737ab5ce558d3a9c740c2bbef5af7eff02504b030414000000080000002100bb95fc3e57070000071a00001d0000007570737472}
\pessHexLine{65616d2f504553532f52616e6b57696e646f772e6c65616ebd584b6f1c4510becfaf28c4815de49d6c388638220901211112c5913858d6a667a677a6f1bcd2d3b32fcc0d45e6c443e29c4b24e01770e7a7ec2fa1aa7b1e3db3637b1d1b0ef6eef6a3aabaeafbaaaa3bc98232e68e93975e2c7c10499e4905cf9f1c1db98f9994ebc799e4bdc9a74c45b1f0dc97cc57c277bf162993424517ac7a1887dc93cc7d}
\pessHexLine{26032edd47227c9673c954260bf74b9995b9fb85480baef6dafd42a4a1fbd02b1ce7cee403e74378c1d25308f8423025b214581ac052a89417057ea641b6c4952f230e92cfb9e4a9cf61c94518a90298e4f8e70925995c8348150f395a044739f7058bc50635818a78022a8344ac7830912c102b278f198a59b0b8e405846281ff7119242c2d0b5f8a5c7d548044b3267e9c155c9ba47f1a7b50137f5da27c25}
\pessHexLine{78e16adb2ce1e089efb8df1c45282d2ae4f0ea787af0cde4eec92b6d77c173861ee490a1c7427d749435b9e3389f1df3558e6a4fa0f26661c4394e96f3140a1f3f02b063e038294b7891d3a174d0c9a5df6a5bab4d3d28380b0c36f3620edf27700fb63ffefe83e3047c0e3e432142ad6114e038061512d8bef98d568c6114d56363bde91ddc3b8411ae8c6002778d9c6a666cc4712933f954a057870532c87b}
\pessHexLine{a3ef5ad10ec0f6fc57880ed0bb294c61d418471a3fa6dda43887686cab7b1edf541b5beda58d253942a00cf88db4f5d49c356ace1c073189d14a9a35b3344b531eee119c296c7f7ad7958db1f2d6a897af90f1f055aadc94a9c7ac50b5d459ab3010a150332f2bd3e0025fae70ec735af5285b41d0538f5aa03261b4729166a4de38607bfec7eed845a6466cc1215ad1ef959b4b44b2c41511ce0405a61838ae}
\pessHexLine{779de05096f090514e99c0432890f988ee40209d9168a9bf8618c98accd544a75421c98680e317841712ca5beba94284296473cd5b93675c405636a1c85225855712212f75d050f8b55ff670ddd57837be6d07687ad7d35a185cb50e255d0df9262699a7189ab77dfb67b49a1e607470d3f6ed5f34df414d002b1d2913437f4a0bfa380ef40a6f3df35981c141efd7c86d34e3fc3f7f57423c2d2429e37a3f89}
\pessHexLine{8db83ea55cc231ba6dc65fcf623e57b458339906244591464ef4520c61a164e963e6d4bf51bee1842d997037ada7096c0ce5e3bc9f25c90994842fbd3ee633fac8e6d5ce4a3b79c598d658cfd1faf65cfa94fa3c280177c70a46b13272d42ca4f5062e0347c7e2602934df70ac72c7b4ef8fe6f88d436a0f5de88f7d0f4c96740e3c1df4686b70c774ed1372b3262d95514338aca4459974c82b4c81a661e4a6}
\pessHexLine{9f6532c08645d90ca75a6c33d5da3e13014f952e6b83595953b24760c3c4daa02354cc10d193ce488e23877522efb3ac65584d9d329d6771604b704ca0b66f7e01d340b978c259517a33b49ef20c4588e579bcb6e73160a104398f71123399cc5055444c9118a42a03c6314ee52526b122a276437b0f9b84ae57ab3478a1df6e27c119575abd4000b49918d0f3afce4c3b3ed6a36d3abbc61ed4d0f604466b1d}
\pessHexLine{0cf2fb1044c8e35d463468b642802c202c8ee665aa9d0f870f307d0ed406a314c13076ef8e6f51d827e3b65a13ab0933c4f70d47388c360df4aad4be410f99aab241c49e6dce1a3fb4d977d364df8dd364014c029d24bad1dd589b44f037f33a9cde9cd8596f43596f7375b6db18ec7454561aa68dcada86a9ad5467be0de6b2268b50cac2ee7b08e968556102109b725fc3c6ba802c45a0a20e253486667afc}
\pessHexLine{3abd5e0b7b0b7f935d221c5aad6417a455c66865587b9b3db79d4496260036a28cbf319bf7a33d1a28e9632b1471b6e412781ae4192a01164acee95a878e6cf2f90257e056743e02a60943d3abe50cdbbedd7068271028eaad8643ef139d4e2caa2453257531b74af67d8430da90c2c57d12f018ef8bd3c1006a35d70a45b733ea18623846b1128ab764e1a6a457d5d766cde8f2e6a16e1587e2895cad598b5d}
\pessHexLine{c978477545cb21dddaaa91d5585daa4027834a4903a132cff782101e425c0f42c42832b2def9fe08b2f8bd0ba029c6ab8ddd0d00445a6e809f8e1d7be1c7cefc7b07f15a28b112fd2d0074073f4f10186bc022207981e5dde4f78c38ad980cb96a2e8559ca61210a414f224dadc085ed9b93792cea80c8c898558f4237bd05aaba668f22fa3ad4e51c82aa61a7ea426241afdf505dde3ad94d921a2a4b0337be}
\pessHexLine{182b411489e6beb7d329561d4af73afe841ecb00e34d1f08d8c2f4067ddf02532452311ac2ef4956284ddf4b4b33c926e2cee8816e66deebae1d8af5ce957cb5be3006ddd1358dd651391b7270bf37d53bcecc35f782ba6f5fb2b5cf577b3abdddb7d6fbd657ef6b1f5a96b4ceee75f48226e350e58fb99be4b2db22c3fd4f1fd8e1eebed55a4fadf52d2e9759803b895fe627f77940f74bfd80803de0a6221a}
\pessHexLine{bdb2e997d5e75ac8be6f9268de68b43dff194e11fae775a62c53b170e72246729b56fb94faec534c8ad1f8008f7a3af480a9b5eb07eabd5ec12c0bec988fac43e02a0d0bab7da7c93de0fb9f83b73d6ca0afbaf6eff510607be7eabe300e327360171d002d1ef4c7e5a9f57f4aac3d7bf57b59c7536d7eed8d0f67d64bbdd6ad2983eec202a71c071ba29db7fe7f01504b030414000000080000002100759fa3}
\pessHexLine{e1070300004a08000028000000757073747265616d2f504553532f52616e6b65644879627269645472616e73706f72742e6c65616e8d56416edb3010bceb15db9b04340eda635a078d2117057a49931c620486418b6b8bb5442a2495d8497a6a50a0d702453fd09ff427794997a26ccb8ee2c4806191dc1dcdce0e49e78a97190641518e339180c80ba52d1cf74f4f3b3d213f2dc65af01e4b6628f9091a55ea}
\pessHexLine{044d107cb8c079a10c0ea1ce339858a16410ecefbd82fe9c25165261acd20bb09a4953a1da54ab729a42a1959aec29992d80ab9c09090933d600931c842c4a0b63f1d5039a0eeced078164399a8225e8999d303943eec99d2de183401528214669f0289b2a2d6c9afbc8adc9fe1c93d2d3bd625ab07186707b0e033880b34581dfe0e2a390969ee07cb87e1ed0738c89e02ebe7f59ad35c7836103adaeeb0028}
\pessHexLine{dba085f36f10c634acf9f8e528086c8a4a630eba94232742ecf36e2dd3534adbc84f6958e376c1074410ce7041f3e7f0f0e3173cdcff8d02a04f38831ec832078e8ec4c3fdef080eaa95c7f2acd4e8100962d969f0482370f84db46e05f33c50fc28f3a00be30565133e1a48e9494fb2b5041c13c5f198718e7c94b30242f485fdfc0e032af4864671d5fa652dc495e2fa97a5b8028c3a4d00b8218d687d732e}
\pessHexLine{72f1802b26a59ca88cd74dd98cade796f8146c8a4cd891981878ffeeb09dbad0bb89c3bf3f2f2b41e8ed02dc8ca71f1e6bc5eb42307aa616a19dccd770b1adeeeb477a0f57add996adf3a62af989c5b78ff5706e6e11c25b75b0b2ea0e9b86cfdb2b9cd0cf1cba8795d1e855f3286afaad52ab405efbb50a572e5cb5c818d5be7ec1f668f4eb498ba7ec0a21f5f56eb5988eabd9679746df2ea9b91cb7964378}
\pessHexLine{4e58808cce8031e9ef667671747bf7a4945ec32f2593b6cc7da7d631fe148f454e3834260e46dc50313b35e7cbf09eb06699f27cab566923bc6cbc6867d5511d58ff8c321cad609a6a3bbfa64c4e11c2d06953f77ba3d36341774a731745515b588b21968ed889fce4f68dd6e4da01c2366eedc6841181513e5d978992537da4a71e68e2809af013f75a5ac1b905b5dace0aaea93134bc03a924ba246faa3b30}
\pessHexLine{2a4777d21c02567776b87592c5c4818e1db3c8f320a0bf00bbaedfff504b0304140000000800000021005720e956580500008e10000022000000757073747265616d2f504553532f526174696f6e616c436f6d706c65782e6c65616e9d57cd6edb4610bef329a637d195695bc7240e9a042960b44d83a437431156e44ada82dc2596a44d193e044150a06d4e05da02057ceb3bf4debe899ea433bbe472295172}
\pessHexLine{9293b833b3dffcecfc29534995f220c8ab792a621059ae7409dfb172958a79f444b2745d88227aa6b23ce575f4941522de23fc038b4b64065f5df23a57059f422357706428190427c75fc0f31ac54033a2b014620b0c4c8b729571040026134845c935b293354b90a45525132197111c9f0481cab98422c69f049e8ae5f7398a964a17412059c68b9cc51c5e3e7ffd3a7ad56869ac0f02369f6b7e052faa6cce}
\pessHexLine{353c3887cdfbbfe0bf3fe9270812be801bae153cf00446a763380d0d4f49de679d39164b1218d5b076fcb02f594767f025ac23bc514713f339b137b32a3d7033007bf788eec2b1b94cdf13c2b164426bc96716b38859ca618400e45848f87becd278ad26abec476353aeae91bf756bf3fe77d8fcf45b4341c36ee114ce1f5354cc41a21d6744301e59881a64081876a924bd7355b2391a462aae585af15d15ef}
\pessHexLine{5cb4cc2944cc1139d79c8ea0cdc38b2028575c699e59a899903f52965dd1137d5d499370d185235a7d083e5fa3b54296f8cc14f5159e589ea76b78a95512f1ba44c2bfffc08ae1a5950952ace4523fd14ba75b73730da0c002607069b0a7501598a078c707108300223b0420a882883385be8b4d6e5a57cce11c9fc0f864901aa0b1e14df780d824b618f47d8e8f360081ac7d0883b9debc27f1901522aca5d4}
\pessHexLine{f882f66beda2df538437a648d3e8fa1e7d8315d2e823de96bea31d7df67ddbe0e313c3a3878ffb5620ce3e77ef29a6c6102b85194fa66867443decb491bec7ed81221c495b879e5eafceba10bcc162ec523da94c3120ed1a5baca9559b3c6d0c0cc6d4308a2a8e5150acb6b863248da92fcc48626a7b655165685f81c67c2b8a72b0c1d445b45069a24d8324addb65bb17a38d2bf2eb829c43a92863b9658411}
\pessHexLine{31767d4424e7a41469e7058a5b0fb1180b0c110a764e32cb6f0ad095eb685149b821a12e976f42bc67dd3733095fa07d932e45cc8fe9649b0fbf50328c262deb0de49b0fbfb6a7933ea783e53de0fdeddb9890372ddc1d266e28bd1a02db37a55acd7957c7ed88fa5c9cb63ebb6737cc19d75ae9194eed3df1bb6d9dd138f4f42d6c7efe1bc72dc6cb0f977b7fdb6b5345840b59468b5421baaddaade0874edc}
\pessHexLine{f666124fcb99bd815e9bfe78e81ad600d247a72df3119ae46cc10a2904ce1b519259fa1a2ed9bc98d952a7c42b35e6a9ea4d08c4d9d1863e9f21f07dd96355a6429addc90c148b9998e448c4d50c5da31fb158ccd4025b4a31d362b92a8d1b21ce557b2b3135a22476c94b13f8a92193fd45352704d3210d54cc64cc530bb379f71666d89538812f1bd429e0abae12cf1c1a38bb8f4783672bffbd41e40c5871}
\pessHexLine{6b8ce7a68b9de727bfc7cf5439c4cff2644f889a9ce865c4815cede787e7d450790c9786b9773beaea83187721a6cca8fdde2997bba17231b1c305398a59519a62f9c62ec477611865b96eba8b57aaa82d0cdaa5c586c2ddc73c1f833b61d678278ca577a26c324e380a969cc7578b17ac74cbd05664f8406c7addd1206fdefed18c8fae15d514a2a68f23df848896e68f0953bb3a48a5334a352a6a6d1621f3}
\pessHexLine{89ebdce8a0beae7bd4ae3f367e98deedd8eb21f6a4dd1e6cc89b15a2d13476c651a56ade9dc93aff4c698f671320b7c9b2f219c5dc976b6922eb68173d890be2191cc2a4a98e1b0d6ab75fa4d77ef996f96824d122f8d6910cfd9a7c20088ab02dc2a05f81fd185029ee565237fd8652667d2069bcb999dbedf2b87d606f9d0d3f2e8bfc6ae980c7dd2edda67a3fbffd19ec5cea06f1a7bae48d70e7d2cec2fc}
\pessHexLine{e90e75b0e36e59dfeb50b70c70ec5d837fd0ff07504b030414000000080000002100cfbe77adfe0e00002961000022000000757073747265616d2f504553532f526177416e676c6550726f6772616d2e6c65616ee55d4b8fdbc811beeb57740e01485ba31d69c65864632fb24fc480ed18766ec644e0883d236228924b52339acde6160439070872dc4b8024bf23ffc4bf24d5dd64b31fd5645392670ed98757}
\pessHexLine{22ab1ff5faaababa5bbbc9e36d4a2793627b99262b926c8abcacc9dbefdebf9fbd8beede6c37b44c566fcbfcba8c36fd445fe7db2cae2693df7ca0bb22afe80569c82bbaaa933c9b4c3e3bf9057995d4b48c5252ada392c62725bd4e2a784292aca6d7f0df420c5591abbc24f59a92348f625a9e44d9754ac92adf14db3a62ddcdc8c9679349166d6855442b2a67f315236c273cc90b9a1178da3c20dd7489cd}
\pessHexLine{dea4a2f5322f58ef6413ed7e4ba3b2bea4515d91c529ff6b3289e91559e765f2639ed551fa3283d9903f66e40bf2f1cf7fff130976f0e96d9494efe87545b210be7dbd4dd29864e4fd2a4a23f1fc8b1713423efefcef8c3c25cfa6f0999019c8a020c16cb34deba448efc96e16c3c4f99f21a720f0d6240ad2e4aa06a2929279a87f6b1bf5354b366411eadfba664ac36a7b5997d1aa264146efe00f6080f116}
\pessHexLine{d01d3c665fce42724a82cb7b926fe87514867d847395501d6ecc80e72139f31a100817da80d07b9c67942c43f697103e53056b2e5b3d0bc9b9d26a4aacd72abb1f7ffe0ffc339980b1e625dd98e6b15ce565091ed06726c12d3cf83ec9c04e3efee56f40f44f781635444248c19a35dacdded1a2a415cdc0286f490416d6bc356c7217821d54a071b5418091adf298cee82db8e4adb4b4ce35b8375533b31d1b}
\pessHexLine{f805b9bc8706e52aaa6845607a7749bd66c25cefca297c4fd81f31130d21ebe8969275c91a31039d25d5ab5a3e4ec4e364a33f8ec563f080f67905c0438238a9566bf64e889f7c302637557c4de17e4a1a37e7cc4ec9ef0af181f30cbaa559cc153d25cc21d8dc152ea66448245352e477cbfa2ebf704e34cfc0f93e00fe2de90fcb945ed517024f6e695927ab63a0c9d931d00480601eeadf103419f4d1852f}
\pessHexLine{282c4c50507dd4e1a167ba5f9b1e7ad6efa19ac01fc63f751d3bbcd322f2f24dbdd57e9e79a80b6a73389a033a7dcf184e7a1e77a7ea87b2fe26cae2248e6a605f516b92c574d76a5275a7e06a0b119fbcf892bfda90fffe437c0835ef3ad7bd6b9567550dd63be05062d0b9dbfee786a320ce26869aa3d1398a63ef78db47b8e80bcc5dcc143208747f3bd7c731ddd10cd79a33eaeac2bcd1501be68c8d9719}
\pessHexLine{aae70d352f729134de38270047e409d089313ffef55fc7e9786174fc14e4d5baa9e281fce580abe9e3b89c0a7328304c10ef66a3fa09e4d39087abd22ec4a750a0a0126898e857edc09817b1073eb96dd789fcd4e3449e5e2303168b7473b7130541b0e01c82d5fc8171fb9451c34747f26b85c76cbb61eeb2af2735dd028a55dee9add605e96b361f4c767b335ddb31857d605e39d24e9a30e888a3a2793814}
\pessHexLine{4555932dc84eb11fc417713ae190e44523d3e48a444ca5b026ad61c1f98438cd833c67d3ef7ae2cf9e406b30b87c9364ac7dd32948106c90d0b4a260a47de138b3227126422e4c6928142bb82167e5831d422e23808373d5cef5803c978dfe9e99bfaf1539e3b5449a94d6e42a29c1af61780c811b9a8a82f7c792489a46b09b71b7e67d701b0a9bcf2d704307e24154142017b02dde95fccaa734a39ba466ce}
\pessHexLine{4d53e6250d89e842582ecc7806faaf5f7dd7bee5069b527d38962678922e984febdeca843bda5575211fe4a64d220c262903dd0b246165537dc9df46a4689c4d73716e24cc6f5d71d624309cba7fc8c6a95b2f6fddf3414c49f8ecdc1e42aa4d88ed56d22e8c9124a1e788208dee7dbb966052108d9765a7c28e8e69139c3d94b33863b3e84c7d09dd6ce9c31b7c63220a116708e19091c61c9e041a35f07641}
\pessHexLine{a21ab861687c473ea808b804315c253b1d16e5c3f502fe9dcfe6fc4ff639e97a5aada3ec9a1e68b9642965cd62e651dc00625b3026bea9e90f0b6d7e9e2b9c090986220c06f3964e84c390fc92b06c78aec64affd19a56bcaf7173948e2ec256d418462bc7a930b6696382d3c6da05cc1b56211e5e906d9564d79d39ad29b25495d361f1b2d856eb253375163b8b141c29b9aac8f35f7f49b2bcdc2c596a0956}
\pessHexLine{f5843fe1c1b40b9c8225a346a143397fc3115b899330d24f9084c0d2568b5422193e0df96b6e0540c28563e1a01879470afeda08869d150ea19111ab78afaeda8b11a2daf875b41c52b2843895f24e3aa7a795b51606eeb8e55b1ef08ae57a5cc83fd232676ae0a0f441b69f5ab0aae462fdd6f413a9b6ab158c91ac5be5a990670dd1982d27b4e04f7d4977acb06765140559f2bfd1e0b16c6306cc4658ed16}
\pessHexLine{7a2cbf2ff38d65ba5d3ee2ccf09c054e82d644f46ac86175176bc1a80066e15b9d9cf75727173dd5495d6efdf9dc7069448847f78f83123443ad8551e9d00a9a2e5aafba266f0c6d948aa66359a30f73acf26382f81f1fe942b16fdf34db6dd9bd78aba3ad254e07be72bad10b013fdbe9c5d656657de6205e6bd9a897ee5568e3af6d58eb013501690ed72a5a58b3031393729b0c73adc7c96d12d3b77995d4}
\pessHexLine{c92dd503d7fd08b53780b69862bb352c11b8ef766bdcc52851ec6abedef376730da21c08656cce9808656cc99808a5cb000fe2f7630cecd2c3c48235ebf25e7f7ec99eb3d6a7e439b9ec125d699186ba605eb86962745e28653464bcac2f43efa24ffbfebe7b7fcfdedf37ef1d88a78f7ab40d97b6c4d3ce0141406364ded7cbac9ed5f99ba85ee657cb2ccf320a59f1252ce02ecc03136e30f2dbe7d4c0d2da}
\pessHexLine{ccc601d38d935d07c36039b01dd84125df12f4dfae77a3a5493372a35e474fb1b4645ff5e050f41c1df03c2fe0755a20709d8ad829b506755dd6d17b2cc57ab7e7e53a4ddf6d3faa291a3bb7630db16dfed0662865510c6d498f3041a5899f013af6c6bd36c43db6c3037cbbdf65782df57e66d7b6368c2e4a8b75f4ad521bf93438c8b4649529157d206bf4a1fa76c547fe8a2dabb46a1cef47a9c4857a1150}
\pessHexLine{2d4d9bcc3fb4955bc2775a3b4e8959fd20f28a9568bf73388acf87ea5329322311ae9096afd7982d0cc24b3a683559c8797c45591a971c7494918d28070f87ca89079aa9f574658a2acbca6c50592d41332188dc401dd3f20e2a4772c8b9a4f527431c352ad8db22bce537ac781265adf1e480c581e873d61ef59d8f001f4def4356a2828f218687c61e530b4ee8410951e4b1a47800d41c51910aea20508263}
\pessHexLine{8e3e8224ef1b0973aa215019653ca34005999e078200f347001103410c033a1c404a1aa5dc117a4fa4aa6b7c267d58c1b213be53519c608b58d657b289aef7ec2bd9287d75c9947558f66050c382bf0550c6723f08a494c05d7df73f3a061e251512a2eb4f82141aafa45f6b1439d0c6216105399ca922822025db2755c5aff11c80f144dc10b54d49f6b568b40706a5d49d84bdad777c9377375bcc16eab11c}
\pessHexLine{f6da51f61a6103cefd78bfc92e457b6b3c67ca0538019cade78edc06e2c65296cc963012ab83f6d7e36dfa70046988653dcd21de06aef6597475dd18cb2e8689c7070a24540fe38444c0113821a7ff1859cb004a18245e20a1b67161042e5c05225c099d0b2154c12308c1c2cb588458ec8111defaefc788c1e9b618618e77548ce07b03315d257c45b8b7fb4b7b38c8fb652f66cd0572cadfd3723370b8e0a6}
\pessHexLine{f523df2d3afef26d7e07f9de4e1c94b9e16760f6cf9f83e064deed31df846d57f53a29959e5e6fd3d1a92c9f7abe2deb75d7cfb7dc46df44cd00b2338d95de759968d77c13dd6b059f46f29ec73ba4068eb10529b5be0341e2f98d46812eb10615c476e2602cf03c66068ae4e055dc8a77a29da612efb523ebf8d1c3ff0ffb524f42761c5bd559b4d57e6b474b0abe4bc9d7dbf4e1979298ce086e72a29a448e}
\pessHexLine{b4a614ec9f23ea944250d52a46164f1416bd98e6839e39dcc34c151bafb5d6b57ce831cbdbf3263c94ab9a1ddccceab1a7eabaf7dde13ac317334b9fcd51bb1be7513b653e004cf27de7ee12b7b0b2ec0d7638eff8957c39c7c738b9a749a87080bb41e3b778ed1a45d0c8ef1c5f73480e47214cfffc50377266cf6d05c5582b100d1490b42231daaaa7a8ef5fd63f7a61ff80d2bea950b9a83d102193b5045b}
\pessHexLine{0d9be470e3ab6ed3666a3d3c988539bedc3d7ee94baee6acec4f11a72a4090ac51d37a9472d64025cbebbc594b896e5823a8e728a431571aae9f0d57cf02a442583877ac39f1019513a46872f47a896a5c06a0b98c0b4f5265886dbc15cdf44ec45d11ff354cd065c07aceaac19280ad2ed709ad9da6c728d4f4d768bcccbf21ecabc93c8a028db28fcb21f48501e2aefabc50701fac56f10a8915e2acc83fc4}
\pessHexLine{95fff5252b1157d72163acf4b0141de76229aebd106c6c35a676a3fa4673e87981158af64efc1d2523733d50b29faf7a236f4a8d3ed76dde7e3fc37e2dc2bc4c30f1b96d7ed86f47887284f7afaf68478b17d87587a1cb0c1d22ea227d8c03e986524d2cc4098c6b749df5cc3835d5e8d5db75faf5b74f75efdb712458e764ffebdd3dec5e28f9e73bf16e6ca280dfdc96899a15b42dfd185b256dc272d4e9b4}
\pessHexLine{7173f46cb464b899d2a3e4c4ad386c83b75fcb5b6e7876d8d146486eec70f102c9cddd09795f56ac26c4beb97033e50352e2a607253356b3bc47d2ac6ae7b662adb76ebdeaa4e3d46a669cce3473e2de036c74aa25cc6e952ab3dd3fdabb152aaf39b27859edfddb1403bf5e203a8780cd7f0fa4bc4ab1dbb0d60c7a2a6a7dd759e560acd8784a9eb04b7c3e252d362db444357cabb4d3051f5c2a4397ee14fa}
\pessHexLine{14574c9bdbcdfa8db5511ab0af9c99827ec22f369febb7079d17c8fa3850d423c2a579e3506bca3834f853cee10e30a9c529fcb208cee7af303e876f51e8cc2a7a68f202f3570e87389567ffc6f389dc35b0b8fc1ce372e8c8fe008fc6afc90d71689d511acf69cf39f396e345cbf1e21463d93e2fecc3ba69863affad8fcae2edb02cccc318e345e13ef76ae97e7e8649c23af7e8230883650172da82be4f0c}
\pessHexLine{d841be3d8dc0ac13daea5f38d5dfd8ab0fbfb8cd0abecdbb842e66bb0acc7e5a76b1dae9f7994bbf2338452d721ca372d3c4271edf18f118395dd0327ade6e73e21e2d3738bda292b2673e68c3afb7e9d4dccc457c3b4ad3e5751ea59585785d456d9f1405dd939386ce95cf7e3e0604b3688dfe78f98aba37e3e5299af2dbdd19171674094d0969a5b91bb227266070a048e94c4ae9dc090d23504171e9a9a5}
\pessHexLine{697eab5ee38c27edfb01c0005f0bc9d7dc8503fe10d0cbd5a0af58ae8168b75d04eea9647b21d7afebcf9dba1e581b212a57a5e02a1b61e8bf3fcbf8d2b5df0ace5d56308ae1ce5efdf865751ef47f25f03f504b0304140000000800000021004ddea57df6050000b016000026000000757073747265616d2f504553532f52617743686172616374657250726f6772616d2e6c65616ecd58cd6edb4610bef329}
\pessHexLine{e656b2a11959b67348eaa269d102058ad4b08f86abd0e44a5c985c324b5296d3f65614e8b540cfb9e4d0be969fa433bbe4722992b29c344093402157f3f3edcc37b3b3caf2b84e99e314f575ca23e05991cb0acebebdb808cec3db5775c6248fce64be9261e6385f5db24d9197ec0a1af9924515cf85e38830636511466c52372f98005c6f16a013719c982da108b9bc88c2947d938bb20a45053f0b780ef7bf}
\pessHexLine{fdf52bb8129fe8cb507ae06ef0e50ca5cfd9aa04e1e1dbd7354f6310ddeaf3530720651544f808a5d234760548fc360ac20221c5e01acfb8265959a715fa0852be44f520ca63e6798e53252c972c1bc25c44b9941886bde1ba6b5cf88e0bc471fffb9fa8f11ed7c246c84364006e424a9be09c15088889aa843584b853fded305412365e83dd5672a7446957015b8729acd139390e4a1501a9dc9cc2f51dba4a}
\pessHexLine{c23583845e8d19b35b7718546f3b7aa3322aa07a1f93df1b680867db8a4180d228a22d69870bd96d7d41118364430225d23a845ca47770390888afd9d3b0c187869f0ac2422f5e415d72b18264170dca8a15e5fe9cdd994915036df0144e28017299ea32a10214b8438e01b29c0d6b02d715bfb66b031dff023338fd52edc18abd62c15b26732571034fe010a5144e5d4b18db3561b1216ce0c696c86f996cf9}
\pessHexLine{72a65e5a2e90b2ce7d4fa36232530a243cacc8165ea3419cd1210db8a8d80aed1f7a41ccd73c66afc20a6e82651855b924642e2e74af0b6c5b70e3798d234d54af31abb0b5be09510fc8cb981e48a42930b51f25a6f7a31e1b8b56a7b0c234d623fec3b6e0de68ab86565b191a6f0d03a17e53e8fa73604b8628691a041771ad0e00a4cb2daf12c51ca210d18b6d30f83d9299302ce8af122eeb2842659e7c7a}
\pessHexLine{aa45395b2e49e3e328f478f2369ec798a73bacde2dd81cb33365f6b3777278d2b3bff98c16873dd2186e7a651f1421b220f721a92f3a4c438c44de4027496132156cf2d56343a850def4105488c0aaad1e00537e3bfc5bc79ace8085a8e3b0fe631f11647bff53c198801db3c190018f8f6152f4a2932be66db5253bbb26448f66902264cf59d9561a36c36e04d8b329ee93adaec1ef02f6404a3126497b54d8}
\pessHexLine{09b5ecf82a64be4e850f3ad5cad41e19f70dca7190664e28c74f81c1883038031e6ce4d66470ffc77b98cfe073d2c2b3da839f60be5f678e9250ac181c592666c6c40b10b9cc16a2cea61a3485762cb2e3f15360db005ad5afd67d67ba76b440cbba2d83578da248b908256dd0797a700067fa5a1235364a082531252b78ca62084b4839a61c83d9f67ec9561c0dcaf205bc46b6f2b866af1dcc5bc8052ac38a}
\pessHexLine{899a0b86e2455d1961a81299d7ab24c735cc3320ac2209e0e0a99ad030ba12cf0c26bf574a56ba0b78d3e6d76d9cb567fef42de6fedddf029373ac43a5760f6ea07608b3b66edcfebadb90f3023f581914fc6551c87c43089ec0b363cf0b30bd56cdb5da19562b2f30b1ae60b7f84174225ab24d25437a997b3814bad77790676c1552835275df6e666e15f210d4c3a862bc2222190f9fe1e71b8fcc0731f20b}
\pessHexLine{16f8ece900503810dbcc42e103adcc072b47d6cafdbb7ff05f5796fd248dcd6776b2127a9cc117086a98395da963d39bec0cd0e3dac409e77953e25b7421b78dd8f8d8b64bde6ea9ceb09f8ea942f266fbc277ad2e1cda66c0cb1faae60a056ecccb48dd077550e1b26fd137d4b520f73ba90f3f16cd0392caf4544c970f44251f126ccb9398af9c7e897d7475d118a78b1b77351dda4612dbddf654aa94bb33}
\pessHexLine{5d335935605a6f6742d4e8cd877a60a5d546f3686e5f1d0c90ff05311fc1c90fa3e308133f595e34c5f9d0ac0935994f8c070a0e72d268b22d4746adef50bf4d8e5c939588c806608bde35c738b4d8a3f865cd5743ef0d192686abbda099364d41389a6ffdae62d47c1d09aaef629f996ab4d8cd24558c15c5608eda5dfa3be9bc35501dcdd438a4b67ad21fa926f2af75f768e37662ad11ca0adc070c503407}
\pessHexLine{c95bb82c93fc161e3e1bdadf948e6129f38c7e55ea19d000f52f3ffae504da23f40af0769c30138872d6b49e61b070ba2e798557eaaa8b1bf65bb44a211e91570e5054ffef509b9cf819f95f504b030414000000080000002100f551a5244f070000271a000025000000757073747265616d2f504553532f526177436f656666696369656e74436f73742e6c65616ecd595b6fdb36147ed7af387b931b474dd2}
\pessHexLine{26402f2986f4b23db45dd01618b022136889b65948a24249b9b42bb08761c8f6326cc0b0c702c3806dbf63ffc4bf64e7909444d996e37445b116814d52e7caf37d3c9453195709f7bcbc1a25220291e6529570f8f0f9f3e0193b7d2c59ccd5a19213c552cffbf4253fcb65c18fc03e5ef0a81432f3bceb9b9fc01739578c8610c92a2b0b184b05e594033f635109222bf9842bc88db66288335152c5229b003f}
\pessHexLine{e1ea1c623111e5d053284db34350bc1071c587102522cff514cb62c859aca5468a65d13400788146ac47b9e29128c88911a9f1463c91a710f39c677101389dc80953a29ca6381a6bf7b22ae54a442c310e40215ef32280cdeb9e27510c8a083f6238101313a15485e7652ce545ce22dee4eabee4e3b18804cfcafbb228ad302ed8f4d1d7a7c694f3d559741434192f7819ca5c273565679f73a6ca116798dbed}
\pessHexLine{dd2dfae779311f1bbf0f285ef0737800b761f6ddaf03f301b7f73d801b5b5b700d7c6bd4b11468d9c3266b24be017bbb03f81a76600345016eeda2ec675ca6bc44e187272ca9f43e077aa70a2db18dae6032a5e2a971272c4a9e17f026336ebc359e1d03abbdf34516f3331c3d121964e8adb6e52f4d84f1126a0d5a72104432e6813133fbe10f370b3a09fb303a479d092f41d1c85653abc12e46b4b8b02341}
\pessHexLine{34650aeb162b76bdb40d50b10ad0489594a879ca4e384cb5ee4693cdc97be94325d98443341ff57bee2c2bd1b9c6cd09b939a977f88a6e46d6497880fa0a64108459720e2f57ece4100e2a91c401cb0997f52865f910eae7b40fa179e0a88d5fb9f16f801fcd8d9b20dec37db7a2063ab9616bf8e6c7b156656399c44e2de31cda983083f431d611f24f83f51a4b67057e7d2c8a127cc2fc3fbfe9f92e0590c3}
\pessHexLine{67056519fc719541cc60ff5e1735310bb609cc3b83415054690b696b7719a88ffb00ddef9441bad509a4c2889e150ba0ee049c03a9b4b846914a9f3e3439e1195273225ed3b990c129123c3ef20d6422a120d538d1c3486605c58d12628a0bda110015b182eb051284d9bbbf1ee049337bf7b75d2796180b858118a6588fa01c61dc732deb86ec639a02345c3e7e68949bd0136ee90d9db41a0c46c7a4c0a5d6}
\pessHexLine{65c6cca39aee30c0cb4c58215be1ce13bda44ab431ee8a516c97ef1a09aa3adda7f0d23e7164a71cdae832431f1dacf21beb7cdea90d2b82659733a19e54c933f28d9377be5160701924625cb6310dcc57b3b61cb175445dbd668f9684e7a666a8d141880ca932ed1081a78747266930fbf177abc612410dcaa82dc31698690dc8b72e3fc4169629ccbeff45cf190cb2cefc574f640cc7bd47b3638fb862e941}
\pessHexLine{bc6f5df533a9520224d73c855b32bbf809c410c5c420c0266c877866d0a305976e34407792e778307f842c2b9421d0a63cc7d68edfc78496ac4ed4507b498bf5fc105e73255fe0660fb1ab4db0af3dc4d539b5476deea907ad777931ed071f36f1c61890deb8affdb1799f3f207a128f7f3bd836a47a135a6ce8fa93e34719d001211a1f9142311254827ea316ec0091c637e0e6eeaa2e6bbb612687c0ba07c9}
\pessHexLine{9a0e763ba12bfad9ad20934a64f7344f4459c5f672b1563569db0ba0eb2fb2f6fe22ab12bf71baf2e8cf25e5b7a2e81aa60b0de9342cecb626fe5510e72fecd26009c719186e00b68c357ffafe2dd24cb3377409f83bce78b0d035cd7b1c3b5bd1fa8b99d26477addbec98ebc50b59e2d5ec4ddac06b11524d9b03b38b9f29e4159715aa8f81d19f635b8e8f6187ef685fc5996e3bd597e1ba6af7f0d30d20d6}
\pessHexLine{97a42d9741acf510afd457f0605ba7b4f59d98b846a1ed1e9b456fe1cc68cff310db8075adfa0dc46a4eea5e39d702b1cebcee2e1dbeba69ae2f9d70cc0da58ea969692edd559d986ece6f9bf3085dc79b7450607798700c3cc43316cf7d4d484820af8838566b7f35a86952f7ce21fe4799a7ac0ce8dca05c8603dd6f919d94a761958913aab43a007a3181315c7a4da8ad5c31a97bbb2bcaa2298c352e294e}
\pessHexLine{e9d4c55387501c93468a3997a79445f381fd92896ea7ddad7cddedbac4e155eee4f4781745a8a35dc6129a534f067b4b0db24464fad550cf35ac5d9fef0272999c6732152cf91f3504b06ba0650b651d9099843a8d4dc7405b07e88f7fa533985a5c173e0b57cf75cb7dee82ea10494a11f6b2c9c0292d6ad69bbe9b0270fa6e1a9aa61dcff3c8aa3687181d2d6113e6702573351d554d3ca8ba611d9dadb09b}
\pessHexLine{0022905c07ded8dcc73f539874665ea9eab757553ae15766dce217e742946a4bbed340d2b1bdbcf213fd66f8e357fefc4be98025f994add51aefad8187d9c59f3d7646bcfc7066bab02b1cdc2d24743904895ff33e025d20cf3b73cc59adaea1e2b8628af773bd43f4a9cce47fa05982e2f21dad5be8a5fbd05eaee99e5caa8a4a16eedeb9e756eaf5cd4df8925ee76078a214e8adf37a5fbff86f5d14988026}
\pessHexLine{f1986a5a160a46a4ec1cef36d9a49c9a9f04eafa77da8c901f5fd29efa539a9c5d7c8be4b6057735ce6d4177db95a681f5fdb9aebdae18f35b8a432b988189a2175c1d66e93f7bd1db90d486586f21f280764e6077e3e115a7f7c78c7f01504b03041400000008000000210016467799680f0000c046000028000000757073747265616d2f504553532f526177436f656666696369656e7450726f6772616d2e}
\pessHexLine{6c65616ee51c4d6fdcc6f5ce5ff18a221099d01b4b769a58898ac6f96803388ae1043dc450161439bb3bca2eb922b9d2aedade8aa03915681bf4981e726881de7b4fff897e49df9befe1c78a6bab8ed31a90447266debcef791fa41745b69ab32058ae4ee73c05be5816650d8f3ff8f4d3d193e4f297ac58b0bae4e9e3b29896c922087ef194ad9745c54e40ada8585af3220f82d7effc24f8293ce2352b9339}
\pessHexLine{f0bc665356c2522eac60529450cf18a4c562396735830f8b55c971465ab0c984a79ce575107c863326253b5fb13cdd00af20c911d4725543c9a6bc42d831e4450d090266046a55b30ceae474ce705ec6d6230084a1c9b9647c3aab094a06199ff21a2a7ec52ac8108172c1730605fe547599d0bc3b737aa230168078154c3882c6812f2b443fa9f530d48520275f2d18f20729ae909e94c1aa42844e3762b04a}
\pessHexLine{88d67214dc793d088a25cba14af14f060ff9f49325f2a92eca2a08f264c1aa65828b35dfdfb33c319c17eb714c3da0cb63b9b973696657ac1e174b920c2c92f5af5852d6a72c4156dcbb2bfe0541c626c8d48a672b06bfc9e110ae7fffcdef203c47de8aeb0842c151bcfb90e7904778f170c5e719e4e2c1e1510070fdeddf73780deec7780d3042012d211ca5455ea18c22f110f0817abe58cd6bbe9c6f20cc}
\pessHexLine{d925fe42180437646b9400ddec47701742e41eaadd34897068ce27b5942c0e6a800e48b9d5b91d71c64ab6486869d9bbdfbd08f6ddfd1c28b06dd181bb08c74619e9d118af23c909b1d4acb81fc13d67c5f5b7ff0802d48f0211d42218a745891a5d0f144578a1afe1faab3fe19cef24eee1995931a3cb0bc5bb233843f9c9295ae8045e8c46c8c58c8dd8056af145e7383e42d12194308157e10c5ec141b50f}
\pessHexLine{9277ba41c0b3e482c18cd3bd34445e3daaf179852e05c28c57e98cc62407e0a9da2406a5b162f7183e59aa0be41dcbb39818190329410cb333c9db8ff27a9427f57b49558fd9a2c049ee13d4b113a9dcd2e01d7e2ee17d18a4de8f135e3e61d34aea387a2b2809f71663d4604a832d1b1ca5b3a44cd29ad44f8d38663d12d83d4691f38a8c14718b1070a958ad204f09f2543be1c170522db0f7114e394a96e8}
\pessHexLine{3a32085373351d2d1294ca6495c318aee0e8e770353a40e5b56a29c0762965938933d284bbf08eb6c1019a3a484ba5f4f46e9e1e8e9e30f4fe15525f41d83dd15168e385ac845afc53cb91965069b8d66ef8fce32243daaca2ffc8d541da2909a58fd411b1ed081c4b3f1243f47caccc0cd5666c80b9dc302a63b882d23d43db35b3057b0c33ccfce14c99797c2187e689dbf15111e266f6f599b7f3bea9b765}
\pessHexLine{ea6cd9d85f998155806792bc4704fda4427ae44d130c5af00c7d2a16c68011511ac33496de4b99b8be4333f75dec588d0b24b75804badb8b130c66783e45d68d0e28bebb43a1153a63147f51d2b1caab460c84c151b64aebbd4a4e885103d2f92a23202cc10320db24192a2e196f3d028c8ac84f4f90371807f94ee6bcdf4b3f2204421c847fff55ce21c7d2f4dd48e06fe1e909f9b6253e7a8fe28424afd58c}
\pessHexLine{119ed76246f87e8c810a1c1ec2bac2b9ca5790b14d7889fba0ce743818671ad22266692a08f510711da568268f3e9060a482e81835c2bd140439aadd32c1323784f5c7abf99362856b3220772d262b1f280223b1806047f2528e911fb78cfd75325f61c8ebf1d471daae33461674b0d7f09c18278fc475650f902c211e6f77ae5932dad7fe15af0fba5dac3d7d1433bbcf9f1e327c3d9146b8ebd9d3cf0109cf}
\pessHexLine{15b25cb6aeba4fa5ee99c38f25654942ecae1897928d6704ce9e49b8c34aa461a4c55396530ac6afc8ec72b8e4f54ca87acee756c3d93a21e88e6518665b0b810bb190626c1233c2e6330ba2440d676280b6a054806c8982db176c44d2bf4fcc368612bdddecbc7914d965677b287107be8e826fdafd883458b15ff1e3129e7aae16d561c2d714b89e785b0a52919337ee11b6f08a08619fec3dc1b8a66b1897}
\pessHexLine{561b8d97e8043846181ec40501f4bd8fc3d1c15ec8e66a665c9d976d24088bb1a065a6d7b9279d528b5892198b5d9ae75def2127dcac6342b1b06ff25f6352ec18b61aa0390317d2a7e645b920db428f8c4e69a19d91704cdaaf64caeb2c94d7f946c424ee33e5f13a03e6be3444db066ef41a90075de0dffdc8f8975090554c3ecc81dc32371ba2774694784c487011ddb9aed612e47a5b87b0a7c7ec735616}
\pessHexLine{707e62695421fa503a6fc7392b1fec48000f96edb941dfdce17ed883101e27a81845352e26e39c8daf882da164cf08bd256509b489a0a2953748e372bc9c0d415b12bd792381b5ebd47694bfc68791f76bc4093b2303daa5ee84031ca9557651d85ab52dae68a06a1d0eee34107142070178128b1cbf4e3ebdc77910c2d2afa3b7412f85ce645abe5b4e251113cf0e44e484d438ec899ca5b880ad6b25d21ab1}
\pessHexLine{e48175c77440886ccdb0ae337a12195b9316ef84225a8823a92a93c432abd38593ab45918d11baa449c6073e4d5706f0b3496607b95c4592f040a23d632790d440718c446c26bd71c5e6684082bb4e888858675c4443b60ab1860dde198fbac5cfaa92e63dbfa42977020b7a8d0e0736f8ab55e5545365e9d22ed8d7d5ccf5882fecdd46de7594367be01c583819736e37ead62b474a228824af2079cfafb3c6}
\pessHexLine{d01adedf3e7ce09733bd8aa6154a57fc3e4838fd074402a76a2a9d1174a4ac5d977f41c95c3823701bfff9a939401ca571c4099bee23a47f76d721c227b8959df70a32ea087989acc9d13cd9bc62021165952a82463274043d5b63d23c5b73fa95c9505a4fdad8491b9ab4a1491b35c92dade8dd7505d629d290d2fa8fb97ccc17fee34c3e468d6a401160366d305c3e6fc1c9e47307d0e966ac2812077c9b59}
\pessHexLine{efbc2d338c9ecab115486c54c611595f45d9e43dedbab2cb73e2a9c35dfca5aac9e4a53ea334c5d1e5c1fd9183b8d11b513ed1d8fa9c5555a3d931b849e21a7c57f7e1c0b766cf5635555d967a8b2d07c3bcae7e4373d0341bd098cef0cf5d693efbd27cee3e6bc7416fb35bcb4149df6952bee8b89ff2e36322e4fa0f7fa4082a13d1013da5d85468878d51c5c17b3c9a17d30319be658de27495267396e90c}
\pessHexLine{ef53ba33a5b1906e9372a47bb7c79100edd7a0b3542f36eb24cc51b1aa49dfc363c11074d677e03c86bb31ecc7d410cd58ca3326dd15014ae6738dbcd4075df852e0dc6799acb7466a69adca054673dc4c1ae1da141a17880d1ab0f56d665b22b5adbdb58e89da66b5628d9bfcd626f9d56780dac39d142a02f46e7691f867edd1d1b3973d1dc34784d4992cbf294377ede4c6ecac77f2f0f4cc07f15cf9d98f}
\pessHexLine{cacec22186a603a5176c70d22fe73ec7fc64b79373cd4651d5c93d0b682b17659da055e9cafd08a7b3fef91c6c069f99b2dcd542c43249141f897f1d55478fadb6dc785399d12931b60ef77ef0a145221252d8b38c120546dfebb9d545e3cb9417f25a6343b821049359b18bfdda4ed4ddb3df9f0edb9276ac828e92ad842793cdcaf200cf0281543bb3d9e168d8f160906bea46edf419d8ab8aab284797a49a}
\pessHexLine{54ef16a07b1cd0159d6d919b57d945b5eb2cdd9ab2aba900d47b4a2a6c6ecd4778f843bfe441db5e7ff51785802d8088c0bb5c512d47dc7fff2f556c9979d5ef0b9543c9ba87ee7b9b492ef2cda6780c74fe5019859dd311840cc13332b6cd7342d75076a1b128251ae564eef5664ca986567979d395387691ba40ac775172ce43c426161e3156c684475a1a83e078dd2ea0abbdbbcae870e3d91b533440788e}
\pessHexLine{16cb12118c34b8d955ec1312a36cfe5cb26c95b28f6a265fddc1dc45bcc833ae2f2d7ba49c913c2996abbda69cafbffe9b94efa206b3394e0c9a62fac1788248d32f0da64d3821ad5e611297c807e485c702917dd06b84bc5e65ac9d7b3c7c01d987204a9a4567c016801cf15ad7dd214f6a1eecc3eb10de87570d05e84a2414d5c4b641b1217f5048fcf0a50b8aadf808bb1b82e2dec9c383621fc42d342dd2}
\pessHexLine{86f09d7660337a238fb76b04b7552906e5154393093a07d3c66b34865b433a8a7003c7adedca17663e10aebc4ca8c0851864bcfa52389ab781d7f4aa708578d2028cc42a3ecd3163a0979a939257456e5e90c148b4e299f796eebab798dd2c3d3df0ebd8e6155c51bf5e77d5afed5bba1de5ea756fb93ac9b2de92d541ebbddefe89de0bb99deff5ca12da83c6dbba835f326ebc8d1b6d9b78d087cc768e5125}
\pessHexLine{fe8da871db5cdea2e87e7bc62e74bd19c1cf06d18513dfd846576363599bec81f556046f0eda1427debf7953f0dea58efa5ea87e10c15b7d254d652d5d15cda6d5f49634931b7b0ccab56bd36cd6349de7edd0981c5c989056140b9ed347003ac3fc0215ee1d7820c7d13ee9fe3548c8e6be20dbe82e840e6a23dc4e17a0a7b6aac8dda1b42a1b9c7ee57d595c8a1010c730221b4f8b645ef5ec285d37af1985}
\pessHexLine{da7336a9759d76ce97c3fc643bccd1450e233bf55c26198d5a8cc87aa84420de9552217aedbebf2722525362b1c54437091773f44b3f4e2225d5508cea036ead12469bb229d80646a392889c7831362078de57e25363fe0bba3db133cd4dfc82dcf3cbc4a987343d03c52c09aa9e9975d55b136a836ea5e617b6acb3de9386d32a5b6c119ec5656b5162bde747571d2589410ae62a9714e31005535aed54045a}
\pessHexLine{4c881c1625c45289727fd5aa5679bd97e262c4b9c50d5e7ffddd7627ea668e29658edffff339bcae2c5b08cfd34e2e516975ee28f3dbc1afa5f55b017225a59fbdf81992c616edff2b84779709a4dfe77933423edffd2bb65697f6fc25e9d24aeaba3f11fb2f7c20a69879ded9ad6d0efadd5a4c7b6fa75b2bb7d9b9574b39d7bb501735229bf2325df1fa10d88578fb6289190a2658f6f35202b54a6a9184e1}
\pessHexLine{25cf60415fc326fe37a9a76c8242101f3a4c382571d3555266806e7d9ea4b896d3f7a526e346010a17a97337b5e90f52b7697ca5b4ef35a810651a6e971b1adf1c899495d27f713a2f96fea8620eede3f79468a6d75042309d2d25a34feeb125c17a5da5dd4efdd243c4b47b09898e86af17acb5babfc30336505b7815feade7a9730a373ac152719a15af273f60cd8b9e3de9f01be26d4eed3b94be0f287475}
\pessHexLine{cfdce10b09bb7e6089eb6ceb477cff4fe6619241f0be5d33c4d197be42ae5d5ffafa710066707430d367b7ea4c6e7f09b86f4b84b299629bbc89c765a7b0e873bbfd919f414f7de407520b283e98d3e78937eb44e4e7b95ec26425e9c8aaf36b3f2a29267e435789a7a3a7db149c369f9d5bbb8d8860bb7a6058e162141929ec3d53e6d3d398d41aaceeb773cd65beec2f37fce6d0b429b05e77f8e6bae1bc35}
\pessHexLine{d3ca6e29d30a9ef35cb06fd06dc9bb76663ff1c0266aa2397cd59fa6d9146d5bf3784721f4358e8572f604929eeb915abd6bffd8cb3365d87768376db754e53923beb3458a62a1a931e8bd6f3101d21b49a46eca8034ac76cb592c6fe6832f29453726b30159c696ff16e53f504b030414000000080000002100163c3ba6e40800000a2c000026000000757073747265616d2f504553532f52617747656f6d65}
\pessHexLine{7472696350726f6772616d2e6c65616ed55acd8ee3c611beeb29ea122c99259895922ce005c688bdb27d8ab1d8bd6531109a524b2440910c49fd8d132007c370ae018c00b9ecc580ed27f0dd7e93791257ffb29b6c529466d681e72435ababbeaaaeaa8fd59a6dbedaa574322976519a2c21d9167959c3ab4fdebc095f93c3cb98946459d3f255996f4ab29d4cfef2961e8bbca2b72077547459277936996464}
\pessHexLine{4bab822ca9defdf96e4bcb64a9f7e605cd00d7e5023422930989a292ee619ea356fa9a6e2af0327801f75f7ee3c38b1b78459292af66f0f37f8d6f93c98aae8d5d619aac6bf82283add8fc4ff08ef8c9509bf9e015b8a440a0a86f4be0d69b09e0c6702ad415011cc399fcec774cbea645492b9ad515333c60768f4b9f26199abcffea3f28f62dae110605dd516ef9025a2130300886fa3d90700af75f7fc7f1}
\pessHexLine{b41ecc26933aa67949b7ed782c4a0be145a141103016b917e3d2b1850b1d123a8e2a80a6805784744f52d8fb4084cbf7efbe5781377117d2f9389c36a7d11598a1c0ecfedd0fe2900a84f5d75dfa3adf652bba324fa750b98531384947540c5ec0c7bb245da1b37a95234b69cd7343a905dc8acbdb901498d82b54cac4a5ad02d711da2eadfde65c6c3c8b655e96583d6371f59c4224c5e451c547e721783153}
\pessHexLine{77b2d7237d38ad4815cc375f3a609d578fe4325f517d929e47c22dc627420d4a8c5771c4e215933d8558c5b11d8b4263312134765de69435cb15ad910512438071c2d0c4272655619b239067e909dedafe04e2ece59106aa14b8ad8558bc855d95641b887bcfb5aa69518dceb6a103e07e0a7537309db1a095eb542437566dd693d3357e7ab32429292f4ef0755256b53a1ca683beccb3aa26590d184a29843d}
\pessHexLine{3f47db4e29cf1396c324abe9869630f543b25a411d667483704ea20d703bdc3f5f29dde9e2fa08e53d21215390ef1166c526f5453c4715425c95a27caabfeefaaa943d9175ea1b95ca833b5ca06782fc3eab551c7d01757f99b644cc82e13a504b43bf2f73ba5e27cb04f786cd46c22dcaaafd4de78668396b27287dc82c52ac4fc447bde3f4846d3975b8a601c88e05e5f48e6ad8c6550100e5afd5f598d927}
\pessHexLine{8d6f1c69272c266823424e851e4bcbb062b8d9e1fba8b471cb8a7fe3ce25e7a08bb2b1ea80211d6e633117ce0431f27938e24aa32ffbc9a6297fd1240c6ca3d04ab86dbc1ccf45987d1ee41637f15a0cc4b106329a01c33c82a60218a86fcd6165bbe50d70d7395671f6268bc16636832df36d946474b435fb55b5613163ddcd6336b1e25be4299c3adb9525d80c00463db21a9df5b529ccb6926c286f9a3a0c}
\pessHexLine{9e9e1dcc04926c64964bb76fe1bbb05419e6bb3a80ee7e2b4be59adac295066603310bf5fc4efd55f2237fad56d922cfee628a1c351245edd1e22164a9b26c902e3b42e309d3dc3a4c99bfd5346cd1a76382d1eec8292d62931a5b8a858b2d72746ab8c04f277f09bb33356c4e87599b488486857e866763254af9da93236f64ae31f44c70d5907ae440cb03bc754e18a46636b4b9481fa511af071d298ce437}
\pessHexLine{8e96cd735331636110cc998e05c220da116f2167db8e0b8624d906c5d446b13e17cb357b53a2478281c39e1a9d2c969505dce15909eb227695ba34bfae9f8806fc2b9a8c9c7dfa325e6f316d4f23b5b8fd4fcf2d6edfd07c4b6b84fa375ae6e65dde78d6d663839853c33ca3ce6ea9e544e220530af93bb42c4854e65c0f871a19199c79a50dec42b229d172b97947d6aebbc84e86d68e56e6e6a88e90e3f53d}
\pessHexLine{6749a5bd1fe0a2470aaea8fbe983870f85418ce79db9a90129ba81303b6b83d4f20eb03d7da5af2958c1eed4e9d0b5d0d459f1d7eb6bae33b50e771d1fda3710f3f34597ac21666273ace06780999cb52a3763314a2bca7d62e9c16feee6f00798e9a582dddce36a83af8003c4faf98a1be529d5f41035102d9bcb8198e3fd9f8fcaf1f35388257ea42166420d6ac6676e027d98c3ef60d6b8c02564754be35c}
\pessHexLine{523b2270b1746aa7b9146f72471486da42d2946f6106acf770b5cf5cc4adc6102f14a444d4e060202cef3b41790a531d18a9191a0066e7d2003039c40ae20ff8b2ba9b16bbcd80694dea3b13979f197a345ad3729b6484fdeeb3c03c9f63762e4b4a58beb2efa2a63e2775b84af68bb45e54345d83c7168abc5ae4eb051212afc9788ed07007ee4f589cbabd7478c0388cbb74b3afdcd8a643778a68aaa5d593}
\pessHexLine{7936cfcff46425347e6e30b712dcaa7b7592ad76fc37354c6bd10358e4aabacc31bcfae1029f1f929a55d93f3029e690c470f3a16c3d8b25a96805f19d2a6dbefed38f50ed22ccbfb94426da281641ab749fc14dbb0d0874fc2d4b3f096095ac1778a48cf66f2d9d25ea1ce336b334cc5ce28fd93da3cf8986ed8b51715caa15919c6eaece60af02e56875e79b9d90e0f57d417733b63a3b653dd8fd54c45951}
\pessHexLine{18cfec1fd974bbd26f0b630e27f60549883fccaf5814f1d9aabeb3aadab7709ace59d34c8f930ef44dd31be9c558390c625c9ca90d2c276dff12ee91d9d730d0d53cf4486cf4fe39e93198e91a7e72f48e5697c828be58dd5dd7b2ce248085fbfc8dd1c8d46cc7f4e25d2cf1cec1b18c3c5e0a78ffe728b057804017d1d5cc62e74cc3b1744f334eb3320ba4007208532d29894b89bb08966a96759b9fec5f00}
\pessHexLine{c6ff1abdead8e5802fb07b552b7a8436247981df1d397a853946aacd2dd5e2faaac31366bebca7241c9d82f1aae5ef81fb7be8b8c882c97f863c580921f38177c9de6baec3939691bc7742761deaa55115365237a13f56ff78387d784a5a7a34ca491f16adb6c132f4feddf718642c9b9c0de5ae828d035e0701e0742f0d715c814038be9e53d73034708b3730fdf7cc33c6f5ddfdbfbf850ffe0cbf87cf94d0}
\pessHexLine{270869c7273c71d35a61837b0acfad0ba5253ea8dd970b62fafa86df0bed3288703481c8b0881a9631c936542ae9a0e39016bfea34d47a4fe80f05e3839a2ee8df1729c5d4c371a3bba2daaaf4d27bae4e4387fa198ba794424b1ba25089b2e2c3077ae1f101c47fd09bf7cae8203cdea25dc4d73b5e269b1835dc75576e3b362f654c239082be74a175fcb00bead6a237555c3cdff41dba751fde6c680ea08d}
\pessHexLine{43fa752510436e049ec0e85a559c1fe0feeb7f65817d276adc85b66ee0ff08eb32dff27a5bb07a33b2503938610cdcf3efb9bf00504b03041400000008000000210044110d68130800007f21000023000000757073747265616d2f504553532f5261774c6f6164657250726f6772616d2e6c65616edd595f6f2447117f9f4f51082166f1eef8ce010401479cad8b404a2ec18784146b33ea9de9dd1967b67bdc}
\pessHexLine{d3b3b673e10d21f18a849090505ef2009f836fe24f425575cfbfbd59dbcbc5478e7bf0edf4545757ffaaead7553d6b9dd6850c82b25e147902f9bad4c6c2a7cf5fbe8ccec4d5a996cb659ee452d94f8d5e19b1de21f84cad0a7987c86f6ba16cbd66b1df6bf345558a0457fdd5b9bc2e7525e7e0e75432b1b956417038fb5ef07df84449c895952b69a074da616934fd9197b554c90d2c725b81d55068914a33}
\pessHexLine{13b4020f06c1ef320949b703901b51d4c26a0342a5e0247b6386a4d7644e0a9934720a57b9cd746d83aa2ecbe226572b903882b668257f5801be2a6b0ba2425d20afad344a14a08d480a1901e0f2b969cd77c25540cbc86b91d8e20650172c73955b0957daa415d4b476aef885acac404caa0c872e1d7c50e9da24320a668741a0c45a328cad133e62081a2f04ba940a70d80fd0cf17f55a1a84b9fbd9bcec3b}
\pessHexLine{e8b94a748abb0d824ada5897e411588beb5f4b61ec420a04fce8274fe85f10a472097ab944c146d32b05efc3ed1ffffa07084bf76b0221a12cf1e943dc9c9ae08f933a2f52503cf0fe710070fbf53f151cc0d114a2caca12c228d1aab2103aed504e26280538ee5f8b3485b0c897169cf2a7b88c9257f80715d22221bac4087ac0574f205cdc805ecb95984cf05d94a20f219e4ca6ac9527b6f2471378da93bf}
\pessHexLine{fdfa5f41802ed146ae879b8d136d0c86ec83361d6e9adf70fba7bfa0cc370884dbd310c1d2ed688208a432a20885cd4e1923abbab0708c226ebd036810a3ad2c6e70854c6c24641b7a669928af3eb2385e618a4298e65592d13bb75b381fac3405ff830d99c227a5ff4101afd229413705f2c3dc458328ca4c10206bb8ec8172d2c2927a18d61e061a1383b1cf3ed618f3dedfb94ae5f59da153e0665d66d02e}
\pessHexLine{46692b2a315c3091c80e4c7d60a57eaa230237b3cf6311efe44cd7cacdf4c9e70027f4dcb32831cf3014594dfbb4ed2df7d6cdc54866a416d2fe7f00451b79249c9ab493c449328d1b3aeda599e15f7ff72864f4f855782688b544718a8c5ec8ebc89079a8df09ff63f215dcfef91bf85993818ad8908f011239e85887c531518f210c9d0d2431892829fdab6196d1a3138c99e6596166daf75fe2b49daa665d}
\pessHexLine{ee1e6fd9c4abb893235eeb344e049263866a396b3ba09cff62e3f71f2f78e3af28c6ce46a2cc81f6e04883f0c20f9f35d0f983e4b4c8cb120f8d4869b37e8907169e73e1f6bbade0ba98b0177e0c87f0f316c65a2d3586ed8ea9dbc302dd9bdb1ab1dc7e93e00f8a3e7a1fe7cb0a7ef98b0f98f162511470bedbec296c07cf97d2e839cf27a9181dd3e1cd24d13f0706489fbf909fe164b89cbf11e8c3d476d3}
\pessHexLine{474e93be73c28c1e362e81319a2e28ceda03c791f420c9b78e9b5189e6b06125a8c6496141473ebddfdba369f33f626f9a6bc4959fd998de2ddd5f337c21f05957b15ec64ac6140e38c69e8db08ab8c4828237d8267975df56da80196c0971bf80ac5323eedb574fcd607f10fac79e4b27bcddac6ab56b3ef347cb99210f379cdd291b534f6169aee03c13d31ea26c7a35349a6b90e99db03b993908e438dd5a}
\pessHexLine{2c3b72ed4e822ef0fa6b3d2bb15fb87e5854fa74bc11699ec4bc55c79a150ac598b7a38cda8feaa7a821c970265694986a319b2d695014096b8fb7f8fc4d4d1eabf2e81ff19bc0f6049b8b73563af58131751e9dbaa2c01fbfc3da2e6e065b43e7d89050d7c32e00bf375c0ef7d6f21f9dfdef1cfd71e57517fb8d09bc467e24f4dde4bebb0bb27796fa7adb7a6798af6ff323131f2df55679ef680f8adbd7b8}
\pessHexLine{87301ce97c34823b9ccde80a07b0e0aee95a47c99991abbcb208bdcfd95cd1fd4f5ec117b2b460336c32567461c4f748b565e022981d72b747f73c392a7ad595e1fd5a9a7f3c6dc88c8c58d68a2cfac071976b199d62993e734df6aeaa7eefde716049ff2ee83437499ddb88792ebcca539b4139e9da496e63d0d861b9183e69363471573b21e74b2f8d1a34b005e051dff1455623e1c00fe0083e07bfda1488}
\pessHexLine{83a8e7c1848cf95e060909a76f727be32e67fad09c7057fddd41667094bc6d609a537a1037b1bcdc02e85b3aa75feb0d87e1da6637f87879f0e1d93280a08b585a2392d776d0730ffbb011bc07d05e805916383fe52b30c7260363e70da74fe13748ce8c7eac843dc5b6bbc35d5ed2b9c8e7c49e8d10ddc0cd5ff70f05efdb77cf493f44c93b7b55360f70cea0487c13df90a5fbba66cf32cd7b86e8ff595110}
\pessHexLine{ab4be92bad1eadf35dbdbbc0af514a39bdb881adcf154cff4a2b3f75815a88ac0c72fbb7c7519b1e35d17d089614eeec7989c64a08d9e9f0efbf41f8000243b113ad0bba25672e1bfd7413e1067804a15b8a02a1084773dd1b78af0e6bea9e8a7e3c4e9a72fbcdece0328d9dfa9c6fe52a426656c88d2cc0c865aee49a3e112db174c13173e3cf76169be24352d4297f00529663218565215655c41f995c74b4}
\pessHexLine{d501160449218502b11288bcb0ee7b8e4a39189a9447cb5d39fd08b9be6758387f7b52a0d06c53741c7432dba18eb575d30fdd23eaa53a47fa54741fada21af35f20ecf7e6287972ebca9520d8727b78c6fdc3a49bd5b66d54565d5059b52765fb920ca96d6b31e2eb5eb03a9b167d9b389e1f62d27e543566517380f40cf217aae8d75e9f922d8846dd0df5cecc72be71517abf635cd0ddd935a0f3b66f4ee9}
\pessHexLine{6b5ef5885f41eebbef74eb1fa37b1edc7d0f661e78271ec18f50ea73fcff00de730f0770d45d6bf70e337f3133dea8b0d6b653b9f3f28f45ddf7cb1d9fec5862fefa47023e8fdf0ef23baf5a1e03f8a316f89f8e01effac5ff06f77e17bf3fecf4a56bfc23fd7f00504b030414000000080000002100b12d1b86140400001f0f000025000000757073747265616d2f504553532f5261774c6f61646572536166}
\pessHexLine{6554726163652e6c65616eed574d6fdb4610bdf357cc514225ba875eead648abc23da5766a070810432056dca1b802b94bed2e45bb466e45d19e0a14c839971cdabfa55fd2d90fd292adc64dd15ed24007723f66dece9b37b354ad785b619234eda2123988ba51dac2b3d3cbcbf41b8545217281d23ed36aa9597dc90a3cb4f382754f15e3a8e3be24f9ea0aaf1b65700e71bbc1dc0a2593443528c1e4f4e030}
\pessHexLine{13cbf30635b34a9b2491ac46d3b01cef3975a8cf35cd47635a8838eef5acad5113c0ddebcee20ba5f953d5d1ac5c425cde7177349dc2b9c4fe8c9de0b6845c6d501b7a0cd1036e58d53277fe0930b9acf0de0c075b625208292c826a6dd3da69d8d7d10152981e251c0ba87c382f3cca6d0d6b3886ed8faf5fc1a881195c84d118469cdebe15126ad8fef45b9c637b732fbf531cd6e36001c72709c0e164a50d}
\pessHexLine{e31c79800c281c187c42061022e99746911d9f0fc967aa95dca4ac6e2a615b8e33618d7750c368fbf3af2026e4488cc7d1d5f72d93b6adbf761e4f65ae38f19d063a9b24217294c67a37fe8cc4f12f71e00ff0297cb947ef5dacc727b0b8a13d25db20946ef83855fe74830b326e65a12abe8b4093aac625735237540b73e8a3544561d0664e72e7b2ba815bb913631f9f88b1c83e808b7efbe87e31a5c161af}
\pessHexLine{ea86684f89611c2273f070f56eb3c900300fb23f2591df90e952521daa8541bdf1720661a0a2b82aa0d35148c072dbd2a8d0b86e51e63753aba6ac6a4a3675da4e84b4b8440d4d448533056e4ed7c805a372708582ceab691b1213a12d6ebce39c55156a5f1c3d75de6f66281b70db81cbf4bad7c42bb83ac397a815ace7412c3d95a57b75f99f8d3d93efa19d91901caf875404f34d3f8ee66f69df2ace5d38}
\pessHexLine{3c37d840303d81554a1146d3b2a3a5c332dcfef216ba3ed9430b82ee40be3d0bded4197a9c98f1cd90f30a2d18d5eadccb805c3c147514f4bea368aa5917ed62d9ef98efda8dce188d95c9549149cc7e70fc8f421e52ea9b6b6a00cef56aa82ff3688185f48e3c3e11e250ca9d03528c2b2857814f52cac3ca0366a1ecbe08e5371e9035368f5191e54a6bba87f629b9430c8e16fbccc44e183d685c0a63ddfd}
\pessHexLine{100ffede0cb96ed0935e89a6719d522a5d5fae5ba6d165260d25e314f3191cc1e743d201740757a654ddceb69307deeee57d45b5abea77e63a0baeb2bbdfdcc3e135553f3c1068cf856f18acca168ea23bbc2154df7cefdfba41de17cee4a11842daffe15514ea21d568dacac2280e5de1a4eeba864da852a77daf16ca3465e36f8acc3759e51af4d5e1829d44fc09cc5a51f19435f4adc2699622ccc2c091aa}
\pessHexLine{913e1328b96f7e2fcd049cd9936cfbe60f5aa13de4bdbf363c33113774ece7d4330d7d22c5ac84af0ddf846149d2a10b18110aa57d735da065e182df6bb06efa7fdf5f3d371fdbebc7f6fa41b657a7ee0faabbba80fed3e64ac67ff98ff34f504b03041400000008000000210089529a89f8070000b92000001d000000757073747265616d2f504553532f5261774e756d657269632e6c65616ed559cd6edb46}
\pessHexLine{10bef329b6e8a15442c9765ae490c441dcb80572490dbb3d190a418b2b8b80b4a4f96351468e4580b639140572c9253df4d03e41ef7d143d49676697e472b9d44f821eea832ceecece7edffced70b588c362ce1d2729aee6d184458b244e7376f6cdc5c5e865b1e069343911d773fe755c8830739c6797bc4ce28c8f995a90f1491ec5c2710e869f399fb31722e7d73c453d73bee0220f7096c55396cf381352}
\pessHexLine{633067411ae5b305cfa389e37c9b06a4238351ceb23c4e79c896301f1739bb9e840c9e0b9218b113368951750983d75196c356d90c96652c16dc0164511edd721672112f2211802e76c5f325e7824579c6f265ccb2e85ac006840505b211fb1eb0c5093e128c2b3e8f970e004ef914c0b022e32c52c41ae0b0e37cf518794529bb0de60597049234be05fdfca6009e798c024e92f2db282e32c64be03a941bc1}
\pessHexLine{7496f04934058b103b6778e0382258f02c09265c3ae13c582a3f384e96a7608702f6b8001b06295b224487355cd823b6fef10f18d10d8063ef60acb6ce2376c89ee8228e13f2a9523a222acc2d414c8e0c48c37bf6e89895a366ab0378ead35159cbbd938806b532d4b2fef0e79dc78e3c76b502149328e4eb0f7f61040dd90f19980e8c5e85d704fc910722cf3c26f82dda1f8c0cbe4fe660218c2f128e4452}
\pessHexLine{e4c390275c8438c69183b429039b6ac02a7d921fb0ea20238a9ee4a6fef9603942f8ec3283c01ea34b212e162d8bf936ce6e35783750763d6677b8d1d50a1c82cad8258d7b55808db7ec6225e0d6a365b30fcc1fc326e7418e8cfc30baf5810b2b5b8e0ac21035ad5aceaeed01cb2b8b28a7df632bdde9ec3e3cebb3ad90f0603d6b0f990a3cf612f02d8a39da1844eb185dd55fc9f21a64c1afcde86c3970a8}
\pessHexLine{e1f50c40da0ea65ac0b0b725faf6e9b02443eccd348997184f6626be63eb37bfa91150fc1ab2f9f8695da08e684880678e70d8954a4a260644b1dc125fd68070711406b5e052dfd0fff25b15d4b30038cd10b3dbb6898ad6f54fbf03609296d5d05fc4a13f09b25c330a38f98b5a176271577bea5a99ba42ca36acd975ca01ab31d6c5229bd122f83e8df83cf451748b9d2c51e8e2989680c3d2304d2bdf4198}
\pessHexLine{3e3031b725bd35365d72a7cd29f73a4eb19087d526f93412d75b905842d215322a0993166d26aa571094159e48a8131dc6f0a4a798bde3698c212bcd449ac634911593090846b37a563221118fd53682223af3e0985bfab862dcca25b0329c3390827de0dd995007a3d89cf9dd5c17bd556c26b69f1b7b22a352e2368bc0d6b04dd7dc079ab92deeaf15d883a06935ce82a86934525e7718d1e2939a0d54abb7}
\pessHexLine{1af88c763f57add173d9e661137ac5951f5ca8280a0124ff8159db615681eace0eb45d29cee48eeac838f4d861b721a917406bd9963fb2ca77dcdc70f4d59ef8aff6944955cad86a05ce7856f9f1c65d2570f8ecdd93246c5bc28467931e6b86d4ce8aca7dca4855d2a4dcda31d0b0b5550007da16d0f07fd95b101fadcc6ee603ff860dd888da45350563f79ba994ff17383328119036a95e2dca3ed0a9d19f}
\pessHexLine{0124668e010382991a30cb7e986903b3ec81a99d1515b2aa79c1e7a675c157b77d9b162dcabb61286b64a76931c39904d4ecffa58d099204aaf8591a87235ee6ecc9e3a73d9d8d67a33bc605649dbae4938a4d6d8f66e96e82484b773a11736b12e8b1f46e8ce878b7a82546061b7b1fa3f1d892409294144af58ecedc5f89a8f9f2a388910eafd51278f68dfa9cb7956e2711b5964d72b5b46d260425a2e6f7}
\pessHexLine{6fe53cbbc68fe9f07a14392dea34e8ebd9b6a301f425c746e5deb9874da7f35d88f535ad78c926b8c8a360be4b01addb9a561995cc7455c40fca00cdc09c7e9a18373747ecf553ad6916a329d4a5382540780ed48f741a880166908a1178687ca16def77dabd8e1b3a60ab68547760e7719c67235d4a74d22e5db2cbf59b5fab2527f585ddf338cbf5b57ecab3624e0df00e41ac2df4b6ebee863511d422a0a5}
\pessHexLine{af7d9a799d5ae575d2d9533eb4bf4a78d6aba91d70576aed828dd3a5e9fa14aa3bda334a4125aa14bf10300d95cba706339a8deda1b26bde7602a695bd6d32dfe10daf08e555b64efa545bd3cef74fc8f6edfe6e3cdd3e03ba5eacfca7f8d8eb9b2c247b70a526dfa77b002a3a93598037f13c7d81d7a95013d90d4b9b97d01bf52a77d36931e15dc855fb5ec007cf4649749224695ca292fbece1578301769c}
\pessHexLine{d0512a0edbc5f1aaf21e738f1ec2e7cdc0934ec03f6aa6c02b3ba9c0e2a4d6a93e2aca57d4a55641d7265d95a80dd4257ec356527e765317acaac21ed61ee9c3894681b7d58ae9a0a77d80817ffe56a5a8bdb95e1bc6524c6f33360bb7dffd1983789b28ec3e945dd7ddcdb1d54bb75abab38b4df6aa09a68ea641e157c350d98deb6c3374778dda56e1e8f5a606561e6d5f3eb044cefe41d38d97f601670ab6}
\pessHexLine{ded00db75a8e86eea1eb59e35c5d4b5b771edb88b6aaf247d16d3757d662552fd3cb326ad8c10a96a2d873aa48ee6672ec0ca865ba1e71d2a9ad51b19aa2180f5fd66fe060c9ca8af54f47ee6973a90a03c8fd0eebe1834ae01598e4809d365e32d53651b949b97ced371125b0d929f867fdf667572da32bb5d34183e13d6158bffda5d57865b378c9b6ac69aaa3dbe554ff74562dc7c4af6bd4632a0d58b8e8}
\pessHexLine{3d99b9580ea6f318e8c219f91cfb0a2c0c606efc0e85c31f8cb2d562a1dd4a28b2ba61faef4eba86a18b1ee35ec42a162d6c17560f9024dd1b1ae7d186d7b7cd8865ae5532c9a6d7554d68ebabaad9bea832a254787dba7b26aacec51ea4f26689ba424860ed299ed205b5c345d8f935fc5f504b0304140000000800000021006c6aea61f8060000001d000023000000757073747265616d2f504553532f5261}
\pessHexLine{774e756d65726963416e676c65732e6c65616ebd59bb6edc4614edf72b6eaa2c158a925d1a5110c74e00358e6195c29aa0c8d9e5c0e490e243e21a29022330e0c45590346e9cc245f205e9f329fb25b93343721e2477293b080c68c9993bf779ee63e8348bea842c16797d95d010689a6745054fbfbdb8f09e05b74fea9414347c9491f59a8694b06ab1f8fa923479569215b4674a125634638bc5c9f16770ce}
\pessHexLine{2ab2210584599a07052d3356ba10d11b5a22890b018b604d19ad0894755a72790949912f651ba86202491644783c609b84941e1c9f2c16594e189421fe44f00ddd7c9f9322a8b2a25c2c589092320f42622bfc501c6f8faae5c522226b88b382becc581524e72caf2b5836f0009e06b470f0f7220c92a08007670b80ddfb3f978d171196a5947191b8bffbe98303cfe13e1c43e315a47fa4297f74f114807986}
\pessHexLine{2f439eddfae834dcc2bfb4a23704fcddfbbfa44237a4a868f8e9ea7cac0ee8f7ac20a9ed18ff26486a62e823582f6d07368e2749cfc0f0bf37206ce91e9cc1d51679c501ea103f46fe2386bd7360f7e60f3895d4409a20acfc348bfc30282bcd088f91cf91575422962063c9162e2db96eeb4629ddddafa4745f07fc84e63942d36359915e5cd74181c7b92f24ab15d2e675190b95f0794d4912f95c117c29f0}
\pessHexLine{9cf2ad11e349cf9a4898f4ab45f63f79d590badfa716e92c8f895428af8bea9c45a491ce91321ca1f9efb07bfd2bffc5633fa001675fc1a978cce10bb887afc28509a9e005374e716a20175b740dcbe57d38c27d7e40f074f41c3ab2b266f7e6833828f389710bc5fa91e0d31f5c0a051cc903e3cd4009214949e4ab8202d7ccaf48599936229b17bd52120e1fabee4c65110aaf7f6b8f4cc942bc9c40cbe0dd}
\pessHexLine{c05a14b90f7ea7ddb12f2d550f808f67cf2d5c62dbc082756b438d2f27c4e73f74bddebdfa1196c8ac3d4babad83d239ce2cf6e7ebb557ac13330e02217a3a6ad1306261c04925e4055a136c88a76db7eec87b875016d5a243e2da2dad6201da97a4c83884b946fcbdacc310f769dc01993ba0e7ea4eca73f1c84a1cb8da723b49093177bd0ce70c2d27b0d523c942d86c6c0906fffcddc2e19a7b63a990cf9d}
\pessHexLine{e83b1ed696b895a4151a9c0e7c728d315e5710a381faebf56a84715a8df22ef6302fe826d6b9b7efc85ed4a13ac729430381558dacb66c82037de0a20b9f43ee82014ca3d90a091df226e4c82a2075c947da81ec48cfb2acf27a222b1b398c4650e04bf1544e6b3e694858738872ef6ace125476fe5979e3f299cfe329e6075124db67bf82b87984bf1a4dc678b708b413eacddc13a9aff6d6f8b8b2fdd76351}
\pessHexLine{4c3693f13ac50aa4fb5141b8f35318e3c849ba92f58197aca519d6761da38be4594a36813d4edaf207431c742a8c8c50c62478074ef6c83036ce8dc36c62a61b45da60561a81dae800e6ea4077c747cce9896c351ca066d8d27b313f3c42edb7a3a3b2ac1819e6a626a0b69ef01b50449e767337eabcd59b4dbc6d41ba55d01ca93366edddeab5d9b54af591cecaab324c9e76b2c5844aebc4be09f0162a40ed}
\pessHexLine{1855cad45b35ca39dacb605896f3a3f15645a573fe091e1e9b23086f660353ba643cd345f293bccc080aac173ecb18231b14e725a467184e337c37c27038a6c48a57f3df0cd992d9f6b1d4ec6eccb613cc9865e60c56e8a7e1d06f86cf6c05f630cf7b4d1caeacb1be8312967abb5cdb386a5a1c353a8ef6c24b14f6c643deb01d2beb7a9cb4d27ed769548f90c6667b98cd5667a33bb675246a2edcd80f09b2}
\pessHexLine{5e04491e07edf78003ad80f335734c540a7e536dec0ad1e9c2735c4efd76dde79e340ba89ce496c3f0f9f86f39d68671c399de71a48557a4fa3403693acbc0d6cfeda483e3e99d4dc4a0462444f9fb8dea71de876e46abd2e2bca759995423139e2270474bb699b772eab2c703d76ab11c96c67da98fd80cbb5474f79865108d58d5efcf37ca5869633e699848b422acf8e4c7aaa92f0e72457d74b00025bf41}
\pessHexLine{30fd1bc45263da00138853d76cebfc72797c4f5da198e3f0eecc6b1a8ebf7c9b5fe398bc57399e7403f6abfebb84b6aff5701d8ebd2ea3d75c667d72b055b76f1cf8870312691ee6799121cd2074eabecb86f75d51012f95147792f34add8b99762fd64aa8cee500147ac759ebe86bb7f5e538748c5511127ee39ed6bae3f61d6525a9bcb24efd82ebe87343b46b90b8dca86b12d99857a495d6060e5f067410}
\pessHexLine{5b1505f2beda1ee633c0e6f1fd0e8fba0833b921b78bdfdcba77b0e4b510db3ba20b42770073775087dd69092bb3c8cdac6f874adb1ced39dd082427c03830527ef831ebb23ba9ca34e0dabb750fb967598df7de680a3158ac645f2e24dd937eeeca8dd0aa794c5fd55ab61a053e45a20a8626502d1af20ca0b6420fc7db700a32c578efdefe3c07b147c6c7d37cf7f69761e36e19bb03e354bf6a3f4fa0d061}
\pessHexLine{ea8c8838035f17d0f131503edb783d3c13b68fc2fd80e91adb9996db49b7d77095c8683761d1c47f11fe0b504b030414000000080000002100352a305e9d0a0000862e000023000000757073747265616d2f504553532f5261774e756d65726963426f756e64732e6c65616ecd5a5b8fdbc6157ed7af98be911b45f6aa4181dad9a0596f8b1868ddc0fb564326287224ce861c72496a25bb5b20288a20796a51}
\pessHexLine{a07d2850e4c540db5fd0f7fe14fd929e33370ec921a55d6f2e068c25873367ce9ccb772ea32c8f37299d4c8acd3265116159919735f9fc979797b397e1f6c526a3258b3ee5eb945693c92f5ed15d91577441d4f48a4635cbf964f2e8c39f90f37cc3e38ae49cd4092561546fc2946c7849e34d4463c2784dd7b424255db3aaa66535253caf617afa86e839ab321404ab19f9f0d164921794932a823f313967eb}
\pessHexLine{df16b40cebbc044e7898d1aa0823da655532a19636c39309f09497340372611a9601c77124162c7105f176e409b914df7ce27d062ffb3ffd0d9e121cbff576b39b30dd5031fc4fff96ecbf79473ef3c99309817fbb99a136e361fde9b292dfc9097c8a29cf33c6f123797246966f604912de50925c0035efb122493e76cd2574070209b23c0ea2b0aa610a889fd5ec861a2ac853873d72862386273dfa68801b}
\pessHexLine{422a50bb54c42b2902496e0a02ac67b87110b31beb0d54f90cfe5a234011471640aedc925709ac0d97955c860ff92a00cee1cc0b12d624d919f6910b0fa605290dd86ab5ffe39730c99f013fd6a4509eb1276573dc5bc7796f9508f1708aadfd577f0162920518ea0837698ca408d980897c0e5f2c0311e29346b2fff2ef200e30de307d9667454ab552d45ff8de359b928edbcbfeeb7fc108cbee6255e2ddd3}
\pessHexLine{1ca0ec4b8ac2e57999116f9443df9fd565c82b5bf4ac478e65ef41aea4c29dbcfdb7ffc6e34fdb47995a06befff63f8d47babcaf63bf61d7765153961df7f95c904dc5f81a986a4e9b59ecb1ecc7c11ed3a64a80ad01f80a60c304e539f69d65c07563e4511222dcd23230904cbc825c93b241bf6b787c0cd8748d2f385e8ad35d6b1b4e2980121eb581da99a14b24b1e45a997bcbb481ca9cbc266a9180761e}
\pessHexLine{4bf46e289cb3ba1254c0139c3e732f126d87ba0389b6a7f131a7f74605e2b721c19b6b8937468378e5a21148e31073a4558c332f3d556f6c1bfb12771b5f7cd1684c1912106a9c99230527560620d6844f468e61198304e4921bc2f59645e84e73c0baa319944afee69d900cb98f5ab5a7ca487878f19414f936a836513425d9260da23ccbb4d7be80c888630095f2cfaa46912ccd196338dff775369267741d}
\pessHexLine{da30a2e2a23eeb610d292c8aa7820550d6ec54a3bbd0d6548ccd5b632db4595360a2861d6cba027034d86c9bf0ca8d3fc800dbf0f72ca7ab158b18e5f5cc9084936e09f7812517c414c6f58fa5331fa0a30da56dd44e52e8a055913248965615f9f8e927dd44cbbd1e4c68c9b80809aecfcb9472a502222348898aa7b18a2739d791e52d2df329c03360fb2a851c8cc74145d3d5c218014c45e3040bc69ccb03}
\pessHexLine{838869c462ea5b595009c5016448b6302c7ded3001fb35040ea5b5515d295a20c45de51f102f6463b4827964cb6accd36e09672939fbe420e7383582ea014212ac360b500aabb43917226298b2b7341e38daef33f41c7cfe432b06ca03a2e7fe8a719291fd577f55b2085b63bffb4d1e8b90f9050ceb9751f1342c811c60c79884e40bb79c80cd0f043266f0f71443061076a92a208115ec9bcd7e3487b6781a}
\pessHexLine{3bb5057ae2ecdefeeb3f133685d9cc9fa5f97a8e72e8ca445ad286aff2342607b7b79d159efff7df234c0d26d9102abc0eb32ff04095e9a98a772ac840145028aace336c850347f48d881ab58619b2bd896997c67993c39d2b559eff103a360c12e4e9908e9d41cd906807c473e0c99653273b1375f12914bdde4760179e94c73f7c5f6c0d25238e9e5ba1bf2947b1a865fc46d7b428595dbf7a55926f85cce4}
\pessHexLine{7230085510b0fa8ddf4b21b0de44dd8b32f885ae95c112acb77c058f26be4e8e8811461e0aeadb4687f85787bc9651e268818ef307d19d36a1c395db04c41b8218cbb52d3c4a59d1b6d9a6ba7e320818b088ecfab0e8ae87c79d1f480d79bd8a17d688d577b17a0471dcf7dd11bf7bf9209e77a5865f1e0ab8823ddbebaebe53af1b95b6646648de5ecf1802dd3af0dc00274e650e16283886d495af29c402b4}
\pessHexLine{89401c4e7175f4092d2848948ea4a79fdc3dfe58d020c8ca24bc6b3faddafbfbb71e47017fc08accb2e1fad1485695215da319e9072c55d3ab5fe62f9ded30f9a50dfdb1e85939fcb36d3657cac8a4108f36115308774fe5dfb93370d05fdb5d82d3435d823ebd7eb7401ff419f85c0131474f6c4e65cb46e43c98a96085df1c301b29fc4f65e16f853193fe60999fd96528d49330d29492f2d5549171ab8254}
\pessHexLine{ad2d48c6dac569a777dfad1d11bb6105d675f6a2b38e01be26dcc895714ca6417730666a10aca8b0a690a1e19660dd0fdf598283fd0ebad8d44465115359d2740c1693494c57209190db00eb5d18eef18f7668b1e163dce854d6430272e0b5bbfe023e9d2095d7d8543a91137d1c6adeac281c96518d98d92d0a4605dabd179a3554004a7a62eeb2d816fb7b087db8a2eef165f400b66e9e212b83541eb31b15}
\pessHexLine{076d5d7553f821e3935a55163eed1e766189bafd45df295c007af106f551fd170db06999bbd46cea416fa995cce175ee1f275121b8573d7e9d42964e5f08deda86659858766cccc228895268f808026aa8c924f183acb16426093208ac5daf541f509abcd9cfe201a310d049eba0dee6820e763a66291554406f91da331891d9899a232cdc7da293eeceaaf65649542b2946e1799d21106072e51b5ecee0bfcc}
\pessHexLine{13f4d514b22e0cd47a593cc58ec6ba24a74f4989c5a331a84d5150c72595d59fb19c78c87505112292eae6fecc6a49bff35b9d99a64852642e617eb8a6b3eabaac9ff398ee141b3ad8d9376fbdcd9b45eac243ddcba93cce1b5e00385368fe3eb012bece8d9e2cd70e90b1cdaa30cd521b24d322099ff362d3eb9c2c5bb256bd4b71193890dc8c60a8d984384b1c659232cb2cda5d0e73497a3660148563c324}
\pessHexLine{2fd9db9cd7612a77ddf9ed8b81e329ddd0b26691830ee29a37b6b33c2a58f9085531a7639d13e3a7c6463d875c0889fb715938d8084f8e8f9a151d27dc5eb4e8ed38304f987928ef020829365522acb583b4ea9701effc6e83b45b56a07b093b37120068c1bff2591bb47d59a1b145ace729985929c383d25b2d14f7d09a8394320748ecb6f4ba8aeb39f173c866c54a04524922e17e83136d5f3b51301f4c2c}
\pessHexLine{ec0fac5ae1c4b56d17aa7728854917a82dddb6f01a57c3431056551e59317f49ebef1c38cc1ef7c58d87f5f676de04bb3d907b1feddaddc46dd89b1fc48f5d4eacd31d99e78ffbd8fbca6bc0a97e00873ad6998c45b6783cd2b59abd03bd93953f966c9dd4769b5e3ceb788ef556196e85404563c27644596e61dfc076164c0ce101324478f9a99512208dde45e643a703231e3dc0a5efbaeab480e23e141d59}
\pessHexLine{86bb96097a4003f831903ca1b0c02cba49c71d08bbb1d5a63b5a1a225b0e0440aad3b1425076f24cb9e7ac9f172337ed6d7bd66d7fd8f3a879cb5643445a61ab81386082f1880d5a3f61ebb686b0f17379bd094bf39b2eb1ee23f288fcfcdeb6db72c142b6f5ee65b2772064b1e4fca9e6bdf93a9e9aa345e940116dbf71dbe1eced756b522c0e97b8462b47fcd06eb0dc1242b04bad706c369eb13b5985ae53}
\pessHexLine{8193433fa41d113ef91990989db6fbae8ecb249816c3b466c7f9dd7634fa911bce8fdb70de0223183b3984b587746dee1fec19ad14c164e1fa173a72ff4a343dde73efb02800490e85c851367bbf1b42bde8ee6c351552b35fb9f9b8c437f34de2160565b97faefd7f504b030414000000080000002100a2a03a3e9d0700003d1c000028000000757073747265616d2f504553532f5261774e756d6572696343}
\pessHexLine{6f656666696369656e742e6c65616ec559cd6ee44410befb298a0392cd3a4e32da0bd106411682906089921bd16079ec9e71efda6dc7f62493052484d00a4e480884c4652f7b00893bf7e54df2245475b7edf6cf4c666109ca61ec7675f5577f5f5777d22c5a26ccb2f2e52ce121f034cf8a0a4e3e383bf34e83ab47cb94153cb4ac77cfd92acf4a36052d58b2b0e299b0acdd9d37e02351b1052b7632915c93}
\pessHexLine{8a84a54c5401094036872a661066345ce143c2f39c45709c2d0bce0afcc0e6731e729ce0c1ceae65653913508619091df1c5a7392b822a2b4acb1241caca3c08591fdfc356879e6f628fd81c2e8364c94ab057700027012fe0af5fe4af83efa71268903c9410571e4e9c3129b1e6cbc1a105a8cadbf7a45a1756de443d3a6ab559c24404768eca6fbefdd901bbc2a7b33048025c10315c6b144e8d4669b4e9d9}
\pessHexLine{2b518e41052bc70b22d4620cdab652e271e570d857329527d8c2816bc7f18a6c2922f45c6e59e8f6ac60a942e34b7cdb61422c884619911312d4acec834338550b7cc8b29455e85faf91d3222bfd7bad7f0f0e61768d2a4b4c0c9019722ea7b8723925e46bd89d31b4acf32e7de04a70da0d865c6704bdd11bd10e732955bd30282b3f135ad7b8412e94cb99cf2e483be99baac8621acfb8d8c68f668699ef75}
\pessHexLine{ac297dd265826eda37a2e682e1766fd2919b18728ed3c65763da3ac20632e980ba366adbea908f05db90d1e1b5f5f495d33ce2d491a0ab8f6e0dd75dabdc353356c5e8964c41ffb88362c541bd828edda25ec8f4d15593f6b6a807c702c6e7e0c72421d02d7b4469429726259202f394159983b22c2999848d840731f942c02e4c9aa1150db56872b882b8f9186548b0186214699d5dd77d9889b20a44857911}
\pessHexLine{4bb4bf3aa8199fef41acd13b0eea5f49758859c09b3069116be5f22ba1dcbc4447ef60b97bb0df2c29154283ddbed21e41df3856c58a940b191d7f760d028311162c28b958d03b5b0561058f82ca8bf8a59f547ec99239d834803b8e9fcdb1fc7c722d0500c3845350018f9851028d338745301ae04ede77232146f39e91705091a3ae74e28b26c9b988967237c4b1259925ad29ab22430b9b8fc83870c52b8a}
\pessHexLine{f497e83e013c86c3772492d9b58f9c8458da0c93e32fff24162a2bf49972b02ca7f306b0bb1ea8abcd9bd68ae2e09241cc09342e6ccb8c74949b6ff37bcfed75b48bab6da144bc62c4a5055fc45811623832ad33a8218cdae23ce195cfe7a57e474bc238100b36425b3efd51f87c2dac3076f8b1b72fd4d9eea26ba6fff512af0a64943e0ddac3ead2d416f105af28eb23b868323fa6c73d780017f88234069f}
\pessHexLine{7d9245f4d2693a0c561c76539e547c5260e04bca6f5c4045df6e1b2c0f9d556009633bb2a506c4284d8018c1448e37690b594ab745bc9d390a91f2819a83b245dbb2ac43a5858ba690558d28ea158be2bd620127451679257573038ef99fdca577d5a0971772a2bbd65617c6202853a69ab562954c399a8c946590e8017ccc918564d6dc3cfb513e481a3b9f228535542f8770733b805549e3b6dc84518f5698}
\pessHexLine{e3f8788baa2586ec8d8a8cc59b5877346e8a732b88aabc34c88dfa7146081cd76b385af084ac509cab15b91b1699ca5954c8b4039706bf1b65dce8d9a6a5e1b1aba9805c40f0254f6c02b1451f24b2220d12fe949947942fd2bad4beea951ab62270cc05a432f424ac621074c6eb62b49fac211aea6d2af2788e9dc304dec279d841e0873a449870d2ca6c7e2c60bec4fdb15900a3a00ab62238dc51158e0838}
\pessHexLine{ea7962f6c2ad6d835cfa6f2c5492864b7382164180b83625666786141feb995b29b75b236e9b11e42f178e9742663035d1b98f61569963f0a9bb194673c0693ede657660abfaa46d536f9eff66df7cf70370a435990612c40ed80ac40bc7853d17f6f1a050372537cf7fd78d3798e7e5de7179a8d419c4cfa6fc34041d2fc91613ca55a78dac79f86afc75a71967c669cb94eb4ee9e6dc52ccb324ea447fb306}
\pessHexLine{abdb9a51a72a79b2a5b0a931acb27970965f7346ef17b1716ac763c443fcd5c91aa404611949a71fdd59b28e64587b6adaa713d27de4a5a3f640b62e5a6d1a3596b44974741769d47a9016dc2a8dba53d6525723367287b3be41ee159322b14d206ada4a78dedeee0db8e56d8c0776230583cf816a79e5f1941e1db8f9fe05dc575f2326327950cd0a4d33525a32d2cae0163a131904802bfb15c30ec55c5e79}
\pessHexLine{f75f2c8b22cf7ed29b7f6d3fdd9c629f2649fbec621914ed659bd2b78b86767bd9f751a5bd579fdd1f406f39925507703fcd223a84d2b5131eff78c52f59a385a1822d401c6abcb6b2592faa4cb7a5eded90bc48181aafe56b23cc03219caf8760e6983a3d152860a9c3592c4fa078c4458a99cf6fbef91aecf2c2d7675cfc412f393449e661815b6c5628ea4242a2d3afd4a71c11224819d4ad2cdc10e4819d}
\pessHexLine{d00f83be11c239856a48ef1c90b1f6105dd8ab004d5b6605dab228574332a9e3a7bef7ae89dbbb90dab47f56409671eb119276bbad54c4844915f77b7312c0a65bdd4c246c8e66baa3a07b42e1b4b718bcfce3556b36ad06008b5b10eabb935b206aa9b043c344619a39f3208a54dbd3dd704e5fcb96f3580f9f0e28f9b13cd2a25245b08ac047b7235b89367b97b3968b952debb6d0d76f913e8c2a0f1a881f}
\pessHexLine{afcf7943584af63b30fd7d7cda9aa6abcd8dba5feab513c31431f64fa9475dc2f632c4b2e85f111bfed7f637504b0304140000000800000021005d8ccf775d0800001a30000024000000757073747265616d2f504553532f5261774e756d6572696350726f6772616d2e6c65616ee55a4b6fe33610befb57f028b58691d8ce16683745b7cd163db469903d2e5243b6699b885e25e544eee3b628da6b819ef7b2}
\pessHexLine{40dbbf955fd221a907299194ec758205ba01d692381ccef31b72a428596e433c18a4db794816884469423374f5f2d5abd175707f4593350d22cbe8e536c2942c5ec4eb10b3c1e08bd7384f13866f5041cef02223493c18c44184591a2c70736ac97f90a43846f582a826190c18ce6649ca39a128c8bfc101cde638c8181a9f887f8341b6c109c511ba0bc25998cdd270cbd0cf31fa143dbcf9eb57e411b8fa9a}
\pessHexLine{c428f691772b9ffaf04346408f9ea3187d8ce0f1399aefd026b8c3fc928c08fb36fb0c25115e073a7fbc1fff873fdef55861c032ba5d645b8ad1ab451006f41aaf19f2e292dbfd06533c4028de46e56270b7c47175a770b80a886d3e8cd6d38995d712af1439465190727da34ae355498a1e7efb535c45a07b0e4f15e9635fbf87e9e7b0d0c3db7f56281f812643c42f60e187b7ffca354bc9f759b1d256ac57}
\pessHexLine{dde9ab512c17238645154543b2caf475db3a79295fa68853218649cb5ca8e081a0a345c0b26f5fa2741462bfa1a6793d5523d36a4d1d9d6b29da5de3946286e34c8b5e8386779ab11fdebc83674145e64b8952b9f89df4253a4701ffc534c8128a1e7eff5b8cf0a8e223f09b4424e6630d13d885d2cc60138913b5058230e7abc24f29089112c28f53b432d31b3131a39a947b85078884ba4dea6de02657ad71}
\pessHexLine{8702504ccece65a4a4be4ae0a523cc11e6ce47810417206680d1014ae270875ed7b443c4e70f013fd361299c983c038a15c96fd09691788d36b505b41875eaef0c57b7f6d27b1f8cee3c309970c85749ccb220ce1408557ccd03eecb2d0997a090e2fd127038dc8f8768c4320c69395a705e324b647600afe69812847c7499c418cd7c7f284cc059e27b74823ca81fa25ef843c49f9c2a4f00ce04a295fed3f5}
\pessHexLine{982d124aa11cdbf43179a8b07fc32031ca7d482cb60d33cd2146ba45b2c495a372cd51c85b12b6d8f0675201f45ae730344397eec321fa3e2d2e709ee178290c73235d994274d91c59e246e9c62a8855274eda4ea4d8e03d12f577e93e3e954fc60e2fab2ada7c5c2499ddc39a9dacfe6d53ede75d75fed084ff7b785646ca8be552af193bc306a4234fa7d21da5f322509ba40020b2a8edb8172586a1dac315}
\pessHexLine{9127906927484ffde256569653bf9ca64c0c40608fbb947be85ce025e84605828d7d2d187c17a11a23ca3a7611a54c13bf9258de6a71a907e6b81586934eb0017f5431d8e1174b4598d790244373931b4b83b7e12c77faf37903b27878c0da2eb4aa48b450f602e129ceaf08690afb2acc1048734fb20db7d1268f8770bfe466a8c777f5f88e8fef8a71b1e9dfcc936dbc3ce14c45748903803e782a07c13b86}
\pessHexLine{c1311fdc59664ee4a032d309b2a0f881f82a2c0cf15096d5d2105c5ba972c9981bf106c883309cad932064169164c126199ee11fe178b5cab424bfc46bf76e75ff527ca2a035dbce21af0468aae9d648c52289649e5b0bb40edd4ae28dcdf902aa99f365df0db93357b49ce0d674d6ef8240cb07d8d8c3d3beb9e08c3b607ff4b82ba20d64d402e7bb6df8ded541099d566580fffd0ec03dd501d7113a87eced}
\pessHexLine{40c10f096eb9bd3be0b62269c22d58ef9870eb0c4110e2f1a10f14d282f182dc9125be0cba12fda26e1fed8b6a177da2d10e72c6d054706fdc372c2b559f00db6a7b791b7e79829e733b6871599b3e8731477436089b31baac862fd0e6c23f0e1e566b3e162a56522b67222332ea6d34e7b1e813eb9e9962400938220dbab6a32452c151dc19f6cbad69c07fac4d1bf7dcfe02a9b2fb0536136d22eadc10d4fb}
\pessHexLine{ef69df8dfad4b151ef7d2c38f3b5adb8ef229cb856eb3a1c3cd36bd5b3c6e1a0793e98b60ad659ebc9b38e83abb380f5e8fecdcbc3edfb14af3221aca54b2338a070519e90a4a37a71a21d719e1828b61f1848643b2fd80e13c579c1c8742ac78c4ccffa9e330ab31d74d26fa39a62446e24c55c720159700f3a6b744e028ae2254d09a0c6c6c3f100b457cf01283ff096838eb945c761d0079104b44f75eda6}
\pessHexLine{07e3e7a42f7e4e9f103fc747c04f67bfe529f1d3d969d1080ee8b3fc8ff15374699e063f0fefd574e367859b7c4f8ad55065ede340be1f944e2c50cac4a125efb11965cdf66dcfdd2893ad1d1da5c6fee3f6fa85054d49dfc3924614a0ea4ba0a001089c29d3135fbcae73369a6a4733d7ab0485440705118e4c8c52c1b6810dac4e7bc60f3bac010b4eec70249b10e838e956c8d54abc5a35e53476cd61016b}
\pessHexLine{1b8ab4f5fea667369ce9d9201b039e3716fcc0dd3fa0d4ef3e9c155b0b47afa09d1cf29cd97b07d14c9a7d36149625265621f71174dada2fe87b10bda87794f4f621e9a423bf8b603065b83d28dcafd7fb3487d5384c5d59ab11358b392d07f72ce88f52ab1d995e28f118a55564382df9171797e58bffc7adb0b2a37495dc63daf5c6044644a8b47b8cb0d82f10a5e79fa3d6fb7caf68299138c36b58e3d417}
\pessHexLine{c4b7803ba730a148b71067684528e00e88a78a94a3db82440c8f82340583aadd63f95c865ef5dd877cc8430d32bad16a148c9fa2cd587fd5a776162bbd5c5d4585a8992fa918baadb385c4cbadf864128ccaf345d8f7274c13ee0f9cf3ae94e5b38e19ff13e46cbb58c074b2a95d22f3a4f687da77b1a952d9dfac865201f6d033e062158cd54f8a66dccc90402557f5431e85fb50c66b11398d8f79ca874590}
\pessHexLine{8a350d9f35a981c32b42d7a7709d9e17ca4a4e50e678631e7d547eecd9e552ba0a6d3e1379dedb0262fdca04ca7b0e8d60082bdc14fc1b1d0d236ae81b8f266694a3356234be10115808b5b213256a016c1851f6e0f640888aa90d1f8e54415b11a26963afa447c605e387403d51a1d98b35ab502382417c150ffa6a77081a54bc7b618188401b12d40162c4012d3c3a7cac61c08437f88e8d019d7aeb085037}
\pessHexLine{5f3bf29f6797e59bfcff00504b030414000000080000002100dc1b933f360600004f1300001d000000757073747265616d2f504553532f52617750726f6772616d2e6c65616ead584b6fdc3610beeb574c5114d0d6b292f4e864f37091020502348803f460180b59e2aee848249794766d24057a288af65aa0e75c7268ff967f4987434aa2b4bb7934898158228733df7cf3a25ccba2ad5814a9f6b2e239f05a}
\pessHexLine{49ddc0f3a76767e9195f0956fc2c7511458fcfd9b592865d8017342c6fb8145174e7f8aba3afe147d1b015d3601a9df155d91c575c303037a2c9ae61293588b6669ae75905ec1a65fce19725376064ab73065526566db662904b3cc5850129aa1b1457688f3760080e706f29d3bc296bd6f03c8972592b7c375224908902c1550e5e0a4f374cdf80544cdb0db49681d26cc3656b5079565532cf1a54abd98a9b}
\pessHexLine{86e9347aee1cbc94ad2870a39252e129cda0155a56152e5dde80b5280d172b684a6618ea942b9dd526859725f31e4586d5994080065ac30cd419cae27fc48277c3dc872517bc61c75be4198d6d9125d44a400d43af101dfaa7353a249831d69ed4ac862dba8fce0efc5856d931bae929b424a7d1f19d281259cd8cc25d17d717d9f6b9831b455c142d32b561f0938258c009dcfef6f70cb625d32c0278633599}
\pessHexLine{06e24d56b58c76dfcdfcbaba81d887ee047ee00284dbc98a02e28a2d1bd03613c69ba6bd24608725eab66ab8c2d81c9428f88617ecf03eb283e953608e1c14a92c93874152fa408cbe17dca611ec938c0ab644d65286dcc06b4fdd2f104b858fc8a69879da4c77066e7fff8b187444c2c91ccd6142e42526280594cca78ef30dcc1fc2a65b41b6392d388ddcad5bae395c851b70d43d5e39999ef2a9e0f144b0}
\pessHexLine{677e2af8ed44d007602a76672236c4612af9cd4492c2e185f872907bd0cbd9b417700f5885c576d73be6c294ef9eccd1c2773047793ad6eba3d3bd690a207623868d2188dfa1988d6a0062ee25b0688ee0de6c14534452e23b4f6d6a3c4025218cdbb7ffd04602e5eddb7f034cb6cb1a6cc0177d8d3b700b597d0e40ccc313c4049dabfeb813e6699e99e6accd73a4abe7e9646e7b9cc502e7ee548292dc3c6b}
\pessHexLine{2e0e82ac50cfa7a33c8c2cc673292945073cb63dc010d004085b2f8c90f997c432b70753d23a5a2738786ad90a3c4645a9d9d24ebe0efcf799edfc8f1610a38c4bd3478b994dedfb0fc98fb005fbaeec607b94eef7cb1bc582a65c48343174eb93fe247ae73a58c39425a0dedb9534334d70c86730d4634df568707403c3d68c9d7b153bd0f342159d66e42925482817a7847ee11b68a694afbf1a5e75fa4630}
\pessHexLine{8880eedd0a85ef025ef99e444a13585b8ad7be417893d65fbf33c0f086898bb5076337cd88b75d24b81c5ab44aef06e6164e23aedadfa9d38824f86ee367c57bf4c7931cedd7ea7e6decb1cfc8bebfeef37d90215404231e673ac6d0adbbf7d96c28acee6e64b0b6c659a5c60ed8e8d7582d36eccafbded5884f731ca6c1a81b38d4cb6ac85c8f1b7869b7a8dce92e784e2a2fee83acd92a1b00ba647c2f2c64}
\pessHexLine{f4cf7756843a48996da87a551afab6a3d7f2b150b6a4af3f60e0708bd969c3f19867d7e86c177ef614f1a02b7cb6d38b3f9ebfc744a0c53a22912c83f3bbf417b6ce68ec3d19e5cc8c90f8cee7052977aad1d04074ceb2fda7b7705eb28468c3815126c100bb98b0bab7eef7f0ba0e5650f27d77aa8e5daf7a3d0b79464fd63eef27fc7f7e82b26bba5e95d86216839b94abffdfcf3deeb8829af7a575842e7d}
\pessHexLine{5291b9c1e914260ee0c54754dde8800dec508116593f1bf0e30fadb7f8a974da72bcb30c132a7ec10cde2e83c96627daf09d215bbf87cfb92cd8881edca4c1ea3578557635185064d1355965110cc3e9f55edb18043d28a3b9e5408b6e0d39c5ab1a7e51ba4e8b0f1aef6bd3a9d5197902a7bb16965cd3a4ed343f4126f0c3193f2bfa451249adffa7218653779144004ede4a245ed812d46585dfb54b49f7e2}
\pessHexLine{98eab1b29a3707677567cfd69277d84e2b74da0f79a912186e62bdd23a531ff6de2efdf16b9dc0133fbc4e29d5d598917d4e2be7aff28e614c892215fab6730f453f17ee5ef6a95f63aed462624aaa996378dca4fb3d9f877318cfcbbe04fde514c513e81b2b7139bcdb73414374b15c4c3e24bf484a39cf3ee0b83b30caa85d0ed0e320d97c2b0d1272d2535173e86dd70717f6c7b58da0622bbe1ca5683033}
\pessHexLine{63fa73d170d3ed3fb9689dba7738ca70b65367c22bb6532dd8d66a0eb4a0feabbe2f95f6f10abfd13a75fb0cf8aab84aa0534f0948bd6ff20795ff00504b030414000000080000002100adcd5ffc9a0c0000942d000022000000757073747265616d2f504553532f526177576f72644c6f776572696e672e6c65616eed5add6edcc615bedfa798a228b274a98d245fa470aca4899da0018cc68883f62250092e}
\pessHexLine{39bba4457236e4ac57721220280a23e955d136bd4dd10668fb04ed751f659fa4df993fce70b92bc98d815e5486257278e6ccf93f67e64c2df275c52793d57a5e95192beb9568257bfcde9327b38fd2cde3562cdbb41efbfaa45c363cffa568f30340f4f99db69445cd6599fd3c95e533acf5d34ff8e54a74fc9c99291dcf64299ac9e4f5a31f4c7ec8346a5636922f79cb3ab16e33ce567a998e5562c35b7c97}
\pessHexLine{822dcaa6949c350a314bdd4a93c9c7051f4c6445da0167ce571cbf1ac9d6cd5cacf1e8adc4ebb4c1f46ec61ed12265b39ca45525b254f28e8168105b4a2639b198b657ace5cbb293bced58dae46cdd014a34d51550779a870d0430299b4eb66bc522301bee3251af4070271a35775109d1b2bc7c56760003ade0c72dd8a6cd924f32d1c836cd64f72603514cc80224f73c834fdef1f61968c0172637e2b5ee88}
\pessHexLine{56a9784decf2261339389a4d8e5e9f4c9ab4e6dd2a8578acae49578eeb89809458a83ea367b6abf949c7652256c420abd3cb9ff1b495739eca8edd3d563fa4d923f6b8e559d971c8870804b97549126bf9a7eb92143abf6258b64d95a000934a26e68a2566c4f92cadd61c320407395fb00f574fd205679f35ec1edbfee69b2fd874a39f2236152b3cf6263cfb70c51a0c6b0cf8f47ed9b0866d5ffc1ef0df45}
\pessHexLine{180020a69c4d185890590152d806ace3fd733623c5e49c95ec29bd81f2942ca95503676f0186796299bd5f82f58d5bac8cd8f6abbfb16376df30804934e05eeeb3e9a9221c84fc8a6df49215ef3a83ff7adcfb019e460a5d42683e6ed75cab82dcc3da135b08d8f8469b0dded76905d3e3d95ae99340780c17c9aa35998f7296b6e67909a7182a84d4f1314d209dd4bb5a093462ed8920490fd3814ae8819462}
\pessHexLine{34201ace92d863440dc3fb56a42ad8be8cad4401614c6343dfcca892932370a3a6b0a94710bf94080d161c1634e37836ef510433576ebc6e397b1741e182186b2c6b1b7823d124d6520fe1190ec7b5652946091a9ff1014baf2b69ac908694f414d25907215710a0c3fd85316658f0866cf89e595d019cb1edb77f6fd88fd949ccec54b18a09f1ac4ac160b3fdf61f1abdb3da07445680ff92e5d625a201c153}
\pessHexLine{85fc6ea45d63aae294428039d12c5d513465f73f572ea0b5319dd560ae5cc1cfa70b705a100e104aee77410f2727113b396653f87b8e8890f388fcb5ca41043e45436cdd7aaeed54c15cb293d3681f627c39390910f7d8b4014d26b072015184e248949243a11464b6e4b49b6820a1b128f26e297fc13382bda7d69b86e256d2f2cc4959bbd69096f029483d53339905b96447be632bd13fd481c85270d91393}
\pessHexLine{47ec8e9d999334e65764691bf6494049cc9cb90338d10a3c076487c4adb3d7273e440cbb330f4471d7882c21b2698aca52c5252de61906b9fb1909c2f19c20d62fca4bc7979b9adf766aeea62e08d2cd34fa83ca48511a38e449114e06b46b8c31531ff7d96aacb482e26556c9a46c410f64b17df107a4ac75c61f7e2039c9222b2849ef38c88eca33c8eed17bfb9986ff42a947da86ae43e6d9cf31ece7cecd}
\pessHexLine{66dd800418d3199c45db4f71194355f8bf38a7e28d847acec6dd885cb63b145bc67c235c5da380e4ef3a23566adc67c60aded8f160f45c073e5530227a2ab2ea30a8ee56087d4de7bb373dd57eecadf7d60ac8abd0ca73ca4236224fcde0d47367558f511e7a1e4576e2ea0a197f300f631e4da5054ef3dc56073d340d06c0fedb533bd505d49df97da8bd16898bf13b48fae87f2d12afac020a64b29a4c19a9}
\pessHexLine{cc33cdfd48bc2c37adb50f50b26363259a437e371e24c2db2c70da2fe0976706f74f6246a3b7c5fa468f14c531b6422c1bd18cfee221caa2c3027689ce98bfef9bffa5136827b66ee5dc579561665e3423eb36cebcfdfa3bdf9d117f68a3b462f7df7ccbf8b6c115073590e7cdc377e3dd9645ed4b096da8e415b1389ac39fdb1adb3030ee8cb325978fbaf9434c3b3365044dfd113ba5a014392e741a5a095a}
\pessHexLine{a12fdfb75ffd352ce6093e7f9627004ca0c405d04c2997343c118b642991b32287ad16142bd56a0192682605261922343576ccd24372ad32534124043682677c22fd901e526c6169f7c7dccff483466af0841371ea9d9e9246340d5f22cc51b585dd7c892d3809ffde80fdedd77f66c7cadf3dac98d288b64e9a3559e2f4d8490f86824268d65dd5b5c74942b422822edb77da25732479d4a85f9027240d9248}
\pessHexLine{2b5198fe77741d9b8acdaadbbd6b6ec502b86395f5b1f797f8963ce7ada04cef28d798898626950fe0cfa4e47306c2b6bffd8bcd9d20ac2f959e1f2b732436b54581afa14493403cbd6d706b194e813047b8e51f99334ead52266abe4c43f60bee798b574826f6e8639fcfe8ec4dcad13e43d5dec86e93ea50aae6d4bc5cbd10967cb8b5b5beb7afac1d7349c23d369ef705f3d86790fe3ac184fe9a536132cd}
\pessHexLine{ad0b68c2ce74c1dcdb3a2cc968635a293fc566adc87b5dcc893783c371f88df377e8805f228d26a4d64c057a5a78fba77f018be7ee2b2b30df239dfa340c0d8e4b2b31ac425fd08ac501a4c57c62fdd9d4be05a294316fb120a88d833f1b155ece16ada86d7c2043debef81d49effc4dd652fd4b8f3a5ab06237d564026532d2d520d90496359a796c797820fb4c8dc98e1ce24ce9b8cd8ed7e1b6cc98afdbb9}
\pessHexLine{6dbffa929531d333c2443a2e927edd32b2d83a3a63b8171c3658a89d3439921d55656e28180733070507eddc9e53782b0f13ad2b4ebddaf460e20df412ee03cf0d225bab6a437b1944d67eec519642ecd5b52f8d39b638ed123b724b689950a7de8b39331bd6c9af921eac752d3dc392fb55d283b5aea527a8de7505b2b3093e54a206f6bf53cadb1da80e3fbb3b7dc744cf8d8256917734c721fc24f8a7bc76}
\pessHexLine{7662fe9e7a4fa78aadd1d35dcbd98df70e07b93b1d7037761635c6616ce2c0cb7117ef8b22a4ed78dc28b54c55edc54e267da1a813cb988d5116053ee480bab6f6d5176ab41fdf6b55aef0fb9c79dbab40fe37d9601d12fd1b03c95b7c8784ee4b86e0fdc41b4a5b4b6b7e95e8c85b944f911d7a6e91f97a6ebdddcf9818e742543c6d68d198108de84747e2c19ed1e9c8a8e89a9d953a63d383ea586f3746c4}
\pessHexLine{83dd55b1197299f94c66ae183dcc5f919df7ad08ab3d56a7a802a835e537236c0b4eb7d354df02de4276c5d3acb06d3e45adea44f4c7f48f4cab105bd44ea6ad3407ef0fc4ba91b73ab8d7b3ede17d589df8386d9de2cef41b7e293f721306f5d0dc3f4fbad9ae9b5ef4815fe43ece678a762a12ec112d42f0bad1f9d93bf19bebb2a31a784f840f9a09ad9177b4d8a9775856aa1bc72e38ede383d68f9ed1b1}
\pessHexLine{b4f324d2a6aa2b29e1ad937c4ded4bcc87a2305ab60ae35a9afe5e498d4fea710251a73b4d9cbb4e92325b2daf0b27afd5be06d245c43eb362bd410979cf19069de35df8277941d34f750cec014f6c06eab8e7b73fb8f1da50d6092b2ed99c6ab18307250e14365d3968d39c0aad67ee55866a1ac8a259a4fed82ad77464d4b8dee7aac7806457af07f8ff5fb553ed3c2d0d25c6cb6e5bc7872a1b9fc542c20f}
\pessHexLine{15f7bbed49c7d048e15ff6b53fb54d60ad36fb3d50a1faed440706553ebe9d44aae6fef73ffd7c11d03fe8f90445a526c7f5826ce135dc02169b80f79e7c2d2fab5aa5941b1343f1ecc93acbc60812557eeed27b90e6742bc92b1755b47bef19f76e7230b150a947b4e5b26c205c7b7ba4a430a7ae583452df55a0930fcdb356175df4d0a598ae25604384a92a81d685539bc40c5a15ef82dd73e88517e35ef8}
\pessHexLine{7d05c2ff41aff43bf4a37e79117a243bec8e634037f7be8183f9fe85725d5fe901ee256f48c5e5734a75759f4154be68c8d7b49d843bdd206794c5beda6d6fc3d67a5c59dc36ead8d3d8db4597c84af3ba20e8d08fa797db448419ca1c535b436a034ff11a1aafa24630a6e3b2f635dd8d3b6c65065ece44bcf39841a3231e61c8b6405eca90c296e921e4fe29e4013b1b6f010d0dce9d9d9e0d7a52fb0b237d}
\pessHexLine{16eaf609e18dbed73adb78e047eae69c40f89e57e552d7ac88d81dc7a6858a55759aa98eaacb5c16fd85a5c766fe433dbda37b4bce96f619d2f77e5b499b63d04af6baa3c9f0d259a2f377709fccbbe1a56e841917dce1eff6979eaccf9117d251f882d2227ecbee6553946677df4dbc69a170bbac3272b52da0d14b21d61a68eb3664dc5e038b76728c2564c46b47dc54b6c09856871c4fdb79d9acf48e722f}
\pessHexLine{1bfd153ebf158770d80a952242f7d362092e70ecf15c4b92bac951da68dc6ed260273e521aa9de55e1f1b01ab4f3e0a8476ae7899037ec729a65a8cf5971d5ee440955c8edafbf0c1b5aea4df9b5a6cc14aad8cbbc0d87811413c3aa53e7ec54efb3c63ac73abee9525e072c54903a2f02a35102f0f6c84e62588a198f66a733d9a64d0792016297797528cc93da8491db8d5ebefd0f504b0304140000000800}
\pessHexLine{00002100c44768e118050000390f000020000000757073747265616d2f504553532f526177576f72644e61746976652e6c65616ecd57dd8edb4414bef7531cc48d4db3536d4b2fa858a05d5ab452e90f5b5189aab526ce4932bbe31933636f3645484854a8dc22212e7b5309780ede244fc2371e3b6976d3ee9616c46a9378ec33dff9ceffb8b4a346739254cd50ab8254595957d3dd1bfbfbe22b397b60dde8}
\pessHexLine{969db1536692249f3de4e3ca7a7e449db4e7a256d624c9c5adf792f769d79695e69a49999a27ecb62a67274e96545b32b25647bc55285734aa26c76365b8645327c9fd2993357a0eb8529a1ab8d37965eb297be509ffb8222886c2b0519a095f1ca923e5ada3c29adac9a226a92d180649ac1aa97b0ad8c84513480a0a7a7afdaaf6acc73dba56353b6cf253e97844d7f6be480ad8a2b40c3b073453f594bc9a}
\pessHexLine{183cb41544c36d1f484933c23dd8d798eeb932be764deb172f92ad8b496264c9be9205afb9f576eb9024019ea170e39a83969261ffddce6d270240f71ab8a729afe949a0d8031c49a7e450337d37234387e4e82a2d9efefa3d3dbccddfb0b3347b9424231e930e386098cea2444669852b68e9148a5e316032baba1377b4f23b34cba8a274dc1852b4f309a92c82daa6ae9afa3afcf97ab4340a7a88dc540624}
\pessHexLine{173ffdd25e1dd25fbfb51750703521fcad3f4f7bda33aa320194a53c58413e303a088cd27549c713e51156bf527d9089edc1daf212ac30d684603775ebc46053ccd577614f20b81edb1835d1ab58a35cd811f7c0ad47abcebd1e3491a7d67149de36aee03c3e3883e391d40df7144d4b71f1f445d67a399d7a39663cdbc7cf7d17d21324286ec15ed56d3becc3729aab6048c79c6823b0df5640b057b0698d99}
\pessHexLine{2d391c64d9ab23a432da6975d0668c2a6aeaa054e7d8162c2fac73684394c2b302dd29b7e3dc70fe24647e1a2b4018a06427f3b7838bb69ddf862099074937d6194527aa55786260733e426bcb87b631a3775617699734abac10ad9a5deb6b514837a2c5cf2f3a376e5fa20fb0015f33ba40dbf85cb9f251b8d52e337a4c41a012f07f85685f68972ed4f9700e88a9849e6958be267bd78d3c7726f7e8c1e40d}
\pessHexLine{39d5320a96d0f6e515c56537cae3f2442bea31cb201712a16c74ae398f3f6364c78797d7ad0fa1c3b6c68cad1e7551c3da6865643037ccb4add544eb5cdf358ad0dcc98e31b034520ff463516ef54367089305ed9936b0181189d49ae4d28be40b8c9062daca6114d68d33618620879423ebd40424fa741784197222bbe2f47c071d37e6d52bdac4192d22ee3dc6e3ebd66a9666b71d99ecc43e3cc4abec6b3d}
\pessHexLine{1fe7296f4a944c483511232eb4175e3d616c7159dfa4c008c3ead90f7d3b8aa8d9e09452c712e02af8fc8172503f9c932d7922b350ebc7cb06237d18d4e1e4f10655af7a3a45d0b9c1e4ddb0bae96cd913a4f44dcd06c9ffb0d217cf7e6f0116cf7e9cff4b211c740c375823ab4acf6f5b574a0de911dd417269fe12485a7059d5f33d5492ab501a6dad7540805aedf91a95679d3864c431bdd7a0946ec93914}
\pessHexLine{c03f98e8aa4001e599184a1c226f7cdba823e1e7650917af460dd1dba2cdb3a51fc1ed5496beade388940873ef63fac770a8e525186dae194573da79d5a3e393161ef4ed6445727325a247dde9ce2867117e8961ba71de00cb9f7fc264e164574b374130e72f453bfd3f133da6c78f5f863fc73968ed5c9b650230b7fcf0f3f5036e48a02c5b0e763bac25a2b778fe473ea0f90063131f878f5d3cfff3ac79bf}
\pessHexLine{1c3ba70c8c5d6ba3916fd0658f29b4fbd8638118d505ae1bce1b4b056b667c9ac30c6cc520c6f1ef00571e6fb432be5e3e5cf11b9c3846f7432d9ee71e51e3c3fbd63440240c6d1b5edcfe06504b030414000000080000002100cc162c40f1010000de04000023000000757073747265616d2f504553532f5265736f75726365456e76656c6f70652e6c65616eb553bd8ed34010eefd144367478a0f5a242484}
\pessHexLine{13890684cee94e77d67a3d8957de3fedaec1dbd3f00094743cd93d09e39fdc5d4e0950801bcfcccedf37f38d324d2f31496c5f4bc141286b5c804fdbb2ccdfc7da89a690cc7bc199dc0ec8fb208c4e162726257c60a195a2cedf31f2c9af91c9594c92b7373858e3f11696d41ef9149d5cad5fc056a2421d988ba08c364a3009dc28cb9cf0467be83d3660b48c100c58879e9c49c7d1890212e3c4416826d742}
\pessHexLine{db3e8035322e59f6c64d9d5193730d4a543ba6798b3e87f5559268a6d05bc67186798ddef48ee3567f46692ccd22b4681c2ad02c540fdda5056c6080081d48780df75fbf6790b6058905dc7ffb099b511d481d26356609d097b6914caf1613a91da9dda4ca6c8c5d0d77b3ba59c53b4afc86c23eb290ab5e56122bfa011549d3d166cd97d136fff601a85c97e581c07978ee40f369c92342db65d92324471bfa}
\pessHexLine{df98d262caf5235ba5c3222d18d3cdc34b3cbe8c98a18e941907c6c7813715673e9c4eff69a3d420353541bb00ac0a42e17974bba52eb53d8a2fa7be764760bf81fe27d8738673d057bbcbe0e96d5af9e3ba2bb3afb4d11a0fcb0ed3d39d5d984406edee3c732b87dcb8c69fcea3fc971c2e9fb0b85c783cefd4d319b2f9906f8eb49e6055e321dfd29d0b7d7846f8057709e9df5080c88dbab970cabf00504b}
\pessHexLine{030414000000080000002100f07f124019090000281e000023000000757073747265616d2f504553532f526f756e64656447656f6d65747269632e6c65616ead594b8b1bd915deeb579c2c82aabad5724b1982b1e9903098ecccd0935da3294ad2955450aa2ad7432db56330268b24fb4c20300c844092bd21fb64ef1fd1bf24dfb9afbab754ea6e3b316db774ebdef33edff96e799b2f9b540c0645334f9305}
\pessHexLine{25db222f6bfae6d5b7df8e5fe7e5364e933bb1fcb5c8b7a22e93c560f0cb1bb12ff24acc489fa8c4a24ef26c307876f1137ab5178ba68ee7a9a0326fb2a5585266a5d0da88a1aad95614674b2acabc88d7718da7a22cf3724c17cf06832cde8aaa8817421972ad443956e485c8e83a66c571fa75be2d52b11f0c9662458b14c651d0d00b7add6ce7a2a4fffc597f0a29d863f9fe771f780dbfb020e4c20f217e}
\pessHexLine{7d0353e8c5d580e8fefdf7bb386d0435e3095dd07e3cc10addffe16f24e8fef77f779f4fe5f3a97dae8c80fff02d28a4f03f414d2d3ffd455a70b0a685ad9152af09594141bcc4f96a11239035ed43f339607bea900e61a8ddcdb7f324138feb72c370bca6f407db26bdb636c06d3a8c2723ed4dc186c0dfbe4d5336a7de88bc145bc2f33a29501a323d914c2bbd655b1adaa9f8bfa3b73af0efa0168a373231}
\pessHexLine{efbfdf9b404e60fee6a0160fde221f14faab3edca87d0de7c26682f7eed4831d1e1c9c077af719f1833d7edb873fc31728b8a2f901b237f14ed0465ce2c0a54e3f1e055cd1519667995853148eeb32ce2ada34f6c02ed36a8dd4a99568b6f08214833c479c576922f22af794b774533573f97011670b91ce28ae69231fa649169749bd69ed7b03759e3774c50d70c175c3abe772d5a890a6509964eb81d20401}
\pessHexLine{337c447d2da48248da0cdb1d19ecc9b94c502b89d73a6e44146911575e42ce6c38ce6d96cfbccc68ab608e94871a1a91f93473cc1238378594499b285a2ff26c5d5ac591eba2ad4a59c4ba18db6679ab9be51d8aa56ef35c73f1d4137cafdd4a7bab0a58b5cc3b55d327ea5997a486899385291f1f95a794611f076dff417f88cd81eef10f9c9b3da26160e14ca70582a40c428cce11af33def18ceb5081dd77}
\pessHexLine{54748abcbebcc6c3e0d2ec9051d08114fb785147db9c8bb1aa796f7b6c228fd5eeb1c9a963932f6f290628038f3a895d906c8e40721772da2a8c34cab3f44037329e5cab23521fe5fe110f9231db18a1e99c6f792654df95d60e349fca9c9702936537113ab54897cec45392e6608f46814d7e4b9fafeb116d74d5ee73b6054eb586de91c029d4d0f4d6ccc1b35a47c548637fae9cba68bd527ee9913d96792f}
\pessHexLine{e3fa6bc47b44f1bc8af295a903ae4957476e94b059569356e5acf5a85361f4cfb17d8172d10c4c4b056440e066d1541b59bd2fa95ca5231b35df7c1103acaef1affa2ede447064a6375b118e39be9f011419500fd5318bc52e1a9fca9485d5ae839dbc3d80d70a38dbf89df560d7b917c01f426f978fe3364efd783e426a479ccf99e7a3ab5ef4aaeb017c65b9f0a75a67c6f2284d45643fb3f3e68b82eb5ea0}
\pessHexLine{0d9fde7883475b0e3b960e12494d0a5ce8fe8f7f1d3863dd4e2c4dedfe9f33ab257ceef4d26cf834296bf9efc4f05f87f37a54ad67ebc1ddea8c47c5d41b84ca8e44b5b48361e204d5e328f4cf336f78ea5b8061c77676063d779ab1d9057ecbf0163ce7520bbf90058edb29875247690d1dba1f1c86a64410b2a18ed9d08be46ee871832177d6f0881db8fcc023e47c65d90d43756de1d2b367bff2b8ad9dac}
\pessHexLine{7c92575b2976c02a59ce66a6f67aef31c5dfb042f60a79e33880080ffb28ef43ed685bb1cfa7d04cd2f672665b70c8d71ded70d8e5c9808baa2e9b459d3368fcfb5f8e4532493b75d381f1d26a9942bf5f75898ce881fa9975d57a8a5cfe59f06cd384483a24e7d3e95ba5ca9c332640dab1696603a2bd98f2558cbd98b217d3f07f70c3b95a78b0369efac440c71cca4e908aee097bc087ecf62ad273d39137}
\pessHexLine{5dc1c1896befaa7bebf65666964f5d6f9315451bde9561645c127036a320e770dc8932e76889b4124ab5a875c532ccd8a53d2f59430aba3596e2d9326f9063d94a2dec04c1c6908b67481322b1d1568610b697876156463f059859a3b428f9944df2047a528e84f3cdc828301605b723e45f84835a945bc454f62c429f21ae0bb0970a29880c61a7d7a0bfcb6417a5a0c3225d0132b150e48ab1888843c5610c}
\pessHexLine{256f818064299ccbbf045e90fe2ce7c97362ee1c4d9d953f778e878358d951b00abdc72bfdcae6c77f6cc61383c262057e319eb65fef7ffc27bfa0baa0df009ce06513a728f17407cfa9148ba6ac10138ac1ea9255222a4a735030f5468a8b1425b9cd7187f9f95754c09b54ec442adf5419b74d4d1c0d6bbf44ef5af4bf53287fd71d8db68a834f1fcd780b36f2b39a3e9f3e868fce41ecd1a1bc7587c92d9a}
\pessHexLine{d02a6cf7cc9be55a70cbc2bdefc802c22be51302339643a242999ee1981955dea4f59a223b3168ab02e5b2d25383eeb0cf00d8d334b73339c9968d7ced88270dd7af2c5b803c8861641fe20647b70a8b7f8bdec828d9d0d52fa4cef981493932dd02825c0766630c21d599368dd133a61be3df4839dc8fa09e7fed6da16feb56c4d9e8018f67daad5f65cb7192c12fe21ac05f6325438ea66b1c95c702184820}
\pessHexLine{0b6518b561fdbc869b5a4e8c1b317b49e8fba44e76497df00e7dfac8aa7529880ee9575b8a9c4b2f98b86f069e6ae48b7694102317d305c8bbfff05e828e625ecd36b4bbacc5762573e6706b947a3ff042d69b6d99c70b5e86f7ecc8519e58a70f8f68993020bc89ca648d0bf206f9861360398bc5ec01cbed40b4199ab434d8794fa69c51e35275f04bea75fa397b2c39ed97cb48f810bac7642878ca94e80c}
\pessHexLine{89905df1a4ce59eaa38d14cd351104666afd9e94fa9494928fabd36d6df5497087b643d1980cd6cca5e6f227913fc806d0d74c163442e85cec1fa05591e7930af9d239da024cb76c4c69b444ce4013a6551d25ab4a821c4cdb09835a967a4a06275d063550bf99d4a8128089ebd82b674bc096feb27e51a65f15eb578b922e38031f71e4742f3671b6164ec5a9e6692b2bec1a8916b733dd9095a74d90c9f175}
\pessHexLine{cdfcf149bff9c3f82e115d11e2c7515cf6ac7c132801d911a507ac2e05f72d4e8b8dcab6b0cf80a7e83e35394e18a35e7379ef709f9bab438be46107a9e7c32f6c4353515d81d567cb9b7424d4c3cfe8696bc69198bcbfaf87b2b187b2b3876c2e0a57d620a0d2096927a3a7d9964ab2d7309f090479c7f09eae6562ffa4cecd1fef5cb4c64e94bc57b38cc94bfdbf25fcfeabffbf5cff0b504b030414000000}
\pessHexLine{080000002100b53b0ded4f0400002b0c000021000000757073747265616d2f504553532f53616d706c65506172746e6572732e6c65616eb556cd6edc3610beeb29a6e865b7b01514e8c985d302dd1408d02606ec9bb110b8121531952895e46e2404391530929cdabe407a08d0f4985c7aef03f821f649fa5124b592ed45ec140516c4929c9f8f33df8ca6aab375c9a3a859af4a9192a89a5a19fa9199a214ab}
\pessHexLine{78c10c8bbf175273137fc754b647ec8ca546a451f4ed396f9b5af3257939cd7151cb28ba77f859f4392db8e1aa12526888535a97a5d0b83e6c9832922b62695aafa511f209e535b6948b9667a459d5588c0f731cb90d94a5610046b226c51bce0c047fe2dd01f10d579d17cb702d35ec95dcd412e6565c4505d3b09359103235149cd76ba345c6c914dc6bc77456084df8d9b36c025e1bde44a6600648cbb27e}
\pessHexLine{e664d612b83261dfcc4a67c53e8643a5024212927ee055c5e8ab383abc174592555c372ce574f2e0f4343eeddd9e38403a8a364c09b6c26b9f5fbea7cb0f7444675dc3bf7841e70b9e8acc5e3df8992edf2faf1c7c584651c6f3e9e36739f461677bf13b24e634cbea0a11c4a14b30ee70d8f64273ac27aa6ee8e83822dabefc853aac2fc9a91cd8ddab3fa8c5d99f9463778cb58d22d8314ce23563c74916a0}
\pessHexLine{dd15025c132d76dad35c7a30d442f298561d828f544c33fe35229e739504602e2c9e1b8f402125360299da07cc936d826fb471e1f164c9450982ec4139779e3dc74286ff9b5f273bf8cdd7d266e27e9faa57c144c890cd9e070a2a3ee1940312285b2b5e4dd385f2483cce24d4c61d70f6499b15423ec5f129fac643f9f4b10dc46c7bf1db207fea84e7f4dc65fb8557b3bb7604769ca421e3ee2a1024f70ab3}
\pessHexLine{abc1bd2a1f1eeee802dd7a655b086ddfbc2b5a0d521f50d1657669b1a0976cdffc65657dffab7895b858c75543450b0305db70886b809e043d3820d0cfa81a22fd86b7e893d6bc8f4fd1c18cee5dd9b0b1a629bbb1b71e2f9c295c2a9e0bc92d56c0fc261900dea437a09c2afac769abef34d5333ab776965100779377ab6b236263a4f2d2aaa29f1fd22274d0d06b614953ca95117947e88c2567da10ba6dc5}
\pessHexLine{64b76bb8a1d17a72e998d00a0315bdad440e794fca8187fa7f24a223d3ece3b48b537c08d1ffdede8271bd686083638b5eaf2cc0a35bb90a8cddbebee8e1d127b03c907043c5a6dfee68df673524f50ad543fa8396e3c7473bc51538e488be2b1617119adde1f53e8cc72102b74dd12e00930ab177ee75499de3cb00528ca2d4022c8ab92fcd49d5da77ccf6b48279fce5bebbcede3953b6dab617bfba18ec4a}
\pessHexLine{6e36c605aef7d83d4de6b1510c43ce75e8761eb245889908c8ec98b511a6a39c891265ca246629b34668300c895ca03887698b58a938cb3a2a05d77622190f3cd72a3119f4925a852c272b8c69d9ddbe5eaebcec2831eeef07a3e1229cb4fd70d1f94f57db0f17dd1cdb777765c02714e9aa4302340253dca26b40fe9fbf7d1a1fab58483560dbd7c0aed5873752f2dcf4cfd398ada996e0ebf9e07e69bb69d1}
\pessHexLine{5f376b5dd0a3daec4eae9573ff1db37fed22b92fed6244e6ebb292f70a7d6fe748ed4de3e8bf504b030414000000080000002100a3a8b018b20700000c1d00001f000000757073747265616d2f504553532f5365617263684275646765742e6c65616ecd59516fdc44107ef7af18c403769adc91d087aa4d11bda63cb6a52d10293a2cc7de3b5bd8bb8ebdce2520240408b58f20f188fa5209f805bcf353f24b}
\pessHexLine{98d95ddb6b9f2fb9cb3dc0d39dbd3bb3dfcc7c333bbbce4454a5cc71f2ea344d4248b25c14129e3f79f972f4920545183fb960612513c11de7931376918b924dc1cc2e59a847c67bef39efc3230e4ccd0e4e53065995ca24c76989bcdc2b192f13999c339421ad1006b9e3bc8a715a507c0da958b0024e45c523484a98e3440e410912271401ad11a4c0abec1467e10fc377a218478c8b2ce1f47fa474a152a8}
\pessHexLine{4a5682e0e925e04055a05c502432ce9844c001e9e792cd514f79560505aa1742eeea015c4fc8207518ad3e13052c0ac1e730af58a9941610c037ac102d84117c11a4498416829881a8645e4988044ee6423a053bab125c82acb02c1cc1e73cc2077a9d176841c9209125945518e24a84239090b2a094b03fbe4bd81c1a27ebf45826708825f358824c32a6fd64d94360e85524b220e163e562e5c691b337761c}
\pessHexLine{1ea04c1e84cc8ef3a48ae64c3a8ec8d1f832c49f0826c9fc59ae2d2df5408f13f059157059654f2e08b94595f1de1e3c155030f47fc89234e17374728ee65e245920315422cb3130a5e0bbe458e387bd88e12a185709a745c0c37804083862b386058fd109eea48d00582480fb70f5d36f9efe81fb0f1d8003f80a9e0672948af901b87761075c7a2ccf90e4a866a7233e6ed57a7007f63dcf71d08da26099bd}
\pessHexLine{be9f532c7db910372341080057af7f84538ce06ec78a55a20f15689a8f26c0d5db3f7d949ba5576fff1a465310a7d0bf6b825907c2d59b77b0a9afd0ca3fd402b0b9e8219abcb31632f4c8e9252e130a5ecaa20af11d3efdf337169e20944da8fd92a5331f8b907b7a0958b2a8f460927a7a6e1c601d8a49979a2ffd46045c4eaf37e709995d62f10c74e939b16cd945000b9f927b976aa28fcccfa658a62864}
\pessHexLine{f12a82956b46f343f4ddda7e838acf441ad9020f2cefb458ce2a21134c425fd52bc4f20878bdae1bd35f5a97d7207078dc4e20f2e01b7afadd5303c88cde9bc39e0c3ab109ad8e0e2743dd0f6ba143e0c60615683f13911f52818cf9101bb0d26014dc94f95172ee27b3d9d50fdf934e6f74a010f79450a869228507651413d0e48e2e1a47aa2cebd278b39a4ea4349528ae90d5c3913d1c4411e1324b40c347}
\pessHexLine{7cd13846e5c54e6335c70aaaf6b121f8368bb0fafb4be1bb814a56485b5e9bd0ae9905264c14fb1758f38dc8928c59708c79d600d2a26dfdb8b5fc9b77a6fe6c08da265fca241cd1d335820d47f1a94352c5fcf5219bd05a09582b3ea3a1812876347b565087b340d7441767fbe48d5ad19137da1f49dc5e5167e36cc57b72597c36daefd4496e154aaa626ada07706451b72437b847f6fe6bfcaa5cd2c6e3c8}
\pessHexLine{1af370973b681c3f406b2d462b2236ccbb519693a59eb5b02a6cc606031f1d624dc8ad096824179cb3f966c452dac238e073b60d3761d80bfd1a81ee3fb057dc844f583c6cd5d429c69152d6940f382963b1e871d602d6e1e354f77175678df505bbc99278260b91a6d820aa4e791153b36edae468b0a19742401a1473a6fab9a12dafcab1d1dcaa52adb50d36465badca6d837a07a5bb9b96ead8dcc11abc0a}
\pessHexLine{11f2794424a0e6c1f40e140e4a00da8ea62a8865b302c5e1fe16b6ba9bd746cfcad17e860ef6a12b005d6f27d5de7a8b1b24c8167b99e647ac088883ad3c917fa9aa6a3a1d6c410c52bb569b6d76bcdb85f3de16080768bb216b1b61c1c9a7eefe569ba03269b06973875abe7e6bd844baeec9ec561c01ea4cd22db7ab0be0128eeb700f605064f2da56804edd7d376c1b9dda0e0d7c60ab46d36e2c1d1a9b05}
\pessHexLine{944a32c57b83d46da45381206f5d470e0d7329b736e1fc70e3af40ab786b6c71f21f55c615c86ea87656b706870f3eb6aadf39feaa1bb46f8f71b1579739dbf90e4e3e4db8c4bf703c455d18f82c9797f8305c2ccfe956eaa65a69cae2041f8d7204584470acebe28addd6a53e45bdb4abe66d4aace90e3788d88e899795581fa9d02da7f3b8bbe2585ffee8cbc7a324a3eb48c1e1d8b3d28d7a7fa9e5d53ebe}
\pessHexLine{7eca1ae1bc15de1ad63507e156e7ca03b16928fba2cb37027de1a8117ed1935dc2b8ba2d309782cff19ccba2e65270548aaa0859a341df727499d79afd8268e90e2cda96572a23130b457badd3136b7a0785f9d81b3c438f0e4629ab8f45eaa4ae2f03f4cf4ce272f1a4c5275512100c695c19a9643f91d3074347babc999f77e7e7c3f3250948b43007cda6c96ab2583ea841ec423e552ff2aa8c9585ea6996}
\pessHexLine{b034f2694e0bac1094d098480d45ef19bb766aacfae2700127086b7afd5edd9ad2e3cf0a9e9b0ddbbade303d89becdbe6f1d5115a2f629d707c8878340296ab958ecf60e87b2ff4299636e70aab4b3838f51797717efad6f2d699daf68e5fa98b974f094dec0cbdc9b76fbfb87ddc6fac65eacee46d496635d47590c1633b39a5fa8cf066aa121284e73f2bc4579b6bdd32aeab6d27d27d222be6a5532c772a4}
\pessHexLine{3e7a3e163c2c9864f5b79119c6c87c405a90b783ce1727f36567dc7c314223070f9cbed6e1d75f5c5c4a36dcf67efe152642a4deff76e73493e988cd54d65ebfc1281d7af2632491ca19735ab6687e574dbb7afd0b5cec92cb72163d535fb2bed49f98f2b548e0c1459310ba3a68557d5fe718ed1b37468db17b770fc66cc7d4ee818667658a4c54964426511c87610fbcfcedeb5f504b030414000000080000}
\pessHexLine{0021004762fecab20d0000a932000022000000757073747265616d2f504553532f536561726368457865637574696f6e2e6c65616ebd5adb8edcc6117de7577410c01e1adc59ad2cf8616d3991641910b42b3b928148110644cfb0b9e498b7e56597b34680c00e0ce52d0910e429701e0c24f982bc271f907fd82f49555fc866b3c9195f6003d6ec709ad5d555a7aa4e75779a074dc21ca768d649bc21715ae4}
\pessHexLine{654d3e7dfce2c5f2570dcdea26fd9406010b1eb76cd3d4719e39ce2f5fb3b6c82bb622f2a58a6dc42fc7473f737e4e1e6cea862664438b8205e4524821d7719db1aa82c1b4dc4424cf082505174d4a761157352b1de7b388912a6fca0d2371456af8d66471989729a96a5a337cebe33823cf49cb3fef79e43a622583077278189755ed14f9352b491e92fa3a27b42609a3552d7fcf629013e42985f7abf8862d}
\pessHexLine{c993ec8a2631a841b3cf2b42415cc9b6b02416780ecd029834d9919a5e901b56e638514acbcf59b0249f3475d1d4e49ac517515d914d9ec204659ef299a8b04209662babf88a39250b1361a8e322a2153bca4bba491861cab20427632dbc488a9205f10657cc55a3f8f3d2711ee675044b68c16638b66a8a2289e10b2ca9e463d0e86209f81b7812d544a326b486312037bf62959336491dc3ab9bb8de1d552c}
\pessHexLine{abe21a3494ae5992c761083fb1ac4638242c85bf8474b468a4acf776e5a0c58e9b0c3f08bb6c62509665e03b54ae5f02588c82ec8296f80dcc10675c26c9013d17726d47c78e93d194550505011c7f2fb83a1af0f28281cf3639c2ea617cf14981abcecb4afc20e1fa00548e439c1935960f1fb71bc05e278a4c41fb8a96315d8353be78494ec967bb82bdf35bf21aa056c39fe4e58abc7e9683f245bd832f8e}
\pessHexLine{13b0501aeda338453382e845f7a63b78f394dcfefe2fe4f4bec4b7f6821cb4dcd032202f5dc7011be7254b4dd1fe3a6fb2a022a70e81ff866f91db3f7c3b52059ebef987e5e907e42e79c714009aad7720396135e8fa8cfd06c16eea86a36ebff9a7fed4cf988f8171fbcdbfe06d015f63894a711f5c9c6710261035dcca68bf380b584b162d4c8af2795c2f463ae3cc201ee6ee54e280c3d12f49eb2e017a1e}
\pessHexLine{496a3f0f7df92f231343e3eaac9eb0edf2049761d132609b3c0089db690d51f99742cd3824117cdba256606dc3d2e0decca69bbbac76698a6bdc8ae544d2a649c5c8a3845615a03a596ea23c861059c459c8ca271924460c397059874c0d42426fdf34b25a8e78debae43e645485800aa29ebc16433ce11f6fce96ab7e3a3ed83fc8588b683b692257625caa2de56d51cd6da7269417c8cbf0e292b575a7b654}
\pessHexLine{57691f6d47da8964dfdba23382dd5bdca133abd7c2b5497d48af255a1b3c54912fceb524f220081ee5697a9e67394c7fbe228b9003e6f6eb3f9373b5e0c5ed9b3f9119b37908ad395885bab53870ee80d5b86c881e100eb609355f6f14ace0eff29abcbefdfa8f28b762f5129713c609948d956e6df5d33adec2129a0cd4f5c9fd0f49372d0cfecfbfc1d635e48f2d38804f2ef2827c3d65a90f75fd0a128236}
\pessHexLine{362651cc5f804ff15244a1284571c0d5dde4d945f9a0bc90a05063ca6b2a9dae6017736fa979c40a96008d28769777bd2144b75363b7307685d401a7d7b584995b6d4510ac123e1e1854c7a0c0d9ca1b86602b427a6ca0324c1c87aed725bb22a2f03da41554cec972727f3253fef7af821cd9f298187e0e04862c8a0e7f0ff33c714548e873f3f0c0dfbaacd62e4f66c05774e083712e79eb2d5c7b8c99a05d}
\pessHexLine{de85d8bd23211952f8d7a69d247b2f0403046538e95b983aa132883c8ebbc5092fad5fbae4982c9e334890d52530d8c53d2871b632c2c78ad22d78dc23c8fcf5d81a5dbd560841c42e0544f8ec2dce5ee007a9cb86b9dc143a2778448bfd6c20a37553d2e4896270fca51123c8d3b81e700f804f97770656f333fcf3d2ee4c8e34c84240eadaa51a38343aaf052768cb2903caccd164619e04c3c9651219cee0}
\pessHexLine{07f19567cceac34ac6cf42749fc795e48e049aea572c097de151882f683b90aa026d7557dfc92a29a4393008ff581c0433610763b5f8be2a35bc2d786d33bea7e749c85b55dd3de18c0991e48d489c0fe43cf0868f802a7b24abd010ecd2870f8f3ca328a5aa8d6f79087f62a21649f33916b631f343d8fdcd05b2f87772a75b9bcc657e9a073eca82170dfe06661f81d25d66ec6d0cc49825818f16e92ba108}
\pessHexLine{ac7330963f9b70aea68d2fb0da0b52abe1920a975c99550db21306234f4426c4afba22ef4112528571ecdc6eb27e2e0969b578f428fac9c76fbdb9217ad37de450aacb4b7c2d47dee37a2ff614f5422fea5a56adcd9ceaf2f172226233c3d623b53b6606f30a740217dcc89a32f3d6ee07ea661f999fc007020f18d30c27e403a16ea2378c1a8e244f2828a40c54fce0fd0f655956c34088fe00fff6512af7e2}
\pessHexLine{aa6f624c3ab7e8b2fe77c79a46c965c6f0756c8f8acf1ef40f3318d428bd94152accf727715cb635580786b1e5b8d53ec2284cace9054c28be92690c6c7ab52f816baff2666e5ca0878bc60ed8c6ddf5cc2bd443713e76a307cfcf13e0287d618f77fbe62bf4b4c603e0e11d40afe111b369e95402d1c0384bf82d5fd7b8290594120446c814f1b5c8d1b8a6ce32a376c59b553bae608dfe65434b642b3f105e}
\pessHexLine{68586404f706b019c3d8a83e77140c3fb06c41704966dd39a4ec74733cc239acb0b76f854c573b036885bbac4b9a55935b049d1b170868b0731c86b75ffece20288609ec81085d066eb9c4192de33a9af625dfcf3c1c807c999cc4bd87f32eccb0e04a09431d0a82435dffcc58b76d9769e481210dca2b194253aeff29e0f5fcd91e06f5eddc26da08641358babb4cd810d127fa0c961c620a36b354c113c610}
\pessHexLine{9ff87108463958c60621df1fd9590fede3a323753220f7b45940f2c10eba878704116e16ab8dedaa2e63c87cb2491aee732fc9d1b1a58714c70e626bfed75cae2570ce4403e66adb40b09aaecded8abbdc8fb97df346e56cc80c178c9c798e9d6295401186816344d576480fb0489f498ed087ff780d5075b38c5d1cb414aeda1d0e208b310a98af35a9ef781c5670f0412d362b049e1047420fc5a306db3a58}
\pessHexLine{ff959aa23de70dbad1e5c911beab64f4c01273f19d90194bc4f2b8e600532c22fc43a4464990857526ed725ff1525964c703b134af6615043bcc29a7edf40106a634c1f613b0160045b961c18b66830718f3d03adbefd5b1489de74d3241b911877dda0064aa2350a5c7e8162683e7470d9bbe8bd91bad5d706beafe605d3a358e350ff4ad48db7520835e038c3941a1f976c96003214df7020ed33cd0d81f03}
\pessHexLine{7782eea985f4ad190a3ac30071b416ca1a1f672ba76bd5eceaaeb42dd41124d55a307f5876717cb2c05d0f481b78cc234f9f605257d49873fbd9a63c8e55479cfc4c94b32a5e89090d43b6a981f3c940c3cd9df7d1e67d2d82956827b4fdb92c01af206f0ff8c16640405f6823367959824472d1803856f103cea10b658cf96acab97cf654965be1c2e8a924484f31c589a885274fc79c41bd80ba9f82577180}
\pessHexLine{140bb5fb1da2ed97be8b44f1e974cfe8767b183d47c19e0045eec1d4803c4e03e2a72077a290f590f3c57b3e1a68026fb34621671682e4925ff8dd2ea3a51f831c821e9965d302651a8143acf3d2e997dcb2caefc6d4b66df57c9e0c1914c8eec645bfa70d63db3e1fe507b1946e0ec14bf2a1f05630af69da83ce999a739a0fec6301232d64f59f211d5c113c02b2eb622dfdc3c46b4efa3d0afdd01753a643}
\pessHexLine{5d0adce5185e2798c937b3ede464d45b7cd9477b6e897333edeb3138bbee71702acd54a76bee511ba6326385bf6dedb5a18d72e74358bc6c39be5107cce691b6d9e48e2e7aa0014463d8b79e5c71bd257cf7ee306d8f2f6860db65d14a08f6476a985ae0d8be051f68c1f3aee496fd0f96c9ded749fd64a44c7296d3996051ec6412f34a2a877e7f9fe7957614ff11ee9fe3e3c797e4d56af85d5debe117c93e}
\pessHexLine{edee302dfef755a7e42b404609df5ee9794d1e93767bf3301e23a874d589e026cf8243e4ed0c89b0504de60e65f26b3d3b7e8ad34ad6f3d9750e3c04088eba6e27afd9a58c564dc9af5b417bcdf90cd70482709334419c5df4d7e6d415bd89c6baa071a96ac87eedbb767a587c0cb3829c12aa09407a38cc34178e43ef6b68ead5e9aace5eadb4ce585b8d108e83505fdc9d56026db50d58823bfd8b553f9910}
\pessHexLine{f6a827a91a962a8b6efcc80e0dab80c541304044cb07edbafc2bf81422d462f5be091a1ec3e4595d5275c74148086724f07a8a2210ad4b76e9f307b8db849bda43393738ce5eba276011855a9f10f1f42dda8ede42d06edcacfa6d3b34a51d3cdc50d30bde190b9e11b26fcdbbc3d63c89f1efb46ced287a68444fa60d3c71c165c3a7b8d0d20edf32d4987c6da79f43447842b15b9e78e41913b7d6e0dbddc1}
\pessHexLine{7184867f3dd7db83604891f063e7d9c2c0ec4eb575e8b6d13a6a7e8740f08e0d4d367c1e7f92be4c01b1878ce526142c0d3ed449eaf09690b2d902f58081f8d133f98485b5914b345bcde519794601dee9b75bb86cfe9eb6ca931100f51926dc2509a2d557324de1cd6ac11629597bf00fe69eb54a4a54cf506b5e072d34f2e43ddd11d35eefccdf9f90510f678d28ff07fe5fabd332d0ab4b06a2aa9d1e485d}
\pessHexLine{a77dcf1537d8b3afb450b169465f4457e2ae977e43a0a30b07cd2cb5d5ee39ecb14fb7f3d70f9297e406bb4c5a4ce81b3cad565dd4e6ac509eb5d2d730ffe1d9d5904e4106caa6dd8fdd06329872ad997294922274734bb56c43d7d2ba63497456922ea4a59a10b1d214f59f89d5110ac03613613ae15557ced71f8d0c4c7d73283844afda59c05a63704763318dd076a594e15b9237ea1685dcac140a611b29}
\pessHexLine{2e1b0ef31dd8427b8e579a5c7543826ffb0bc4f3e5da373945591199b33f2662c04dadb7ffff0f504b0304140000000800000021003730065d35080000281a000020000000757073747265616d2f504553532f5365617263685265696e6465782e6c65616ebd59db6edcc619bee753fc45817437a0d67690ab26362a393650c069d248402c08dbc52c39bb9c353943f1a0dd555aa0408320bd6b1be432c86dfa}
\pessHexLine{04bdefa3e849fafd333c2f25cb3250199049ce7f3effa3c484652c3d2f2d97b10a4825a9c90afaf2c5e9e9ec548a2c88ce3211e0fc771772979a5ccea982cc655028a33defd1d1afbc5fd37391a632a4cb52e8a24c70cab8b455454445244904452962cacb348d15e032a1df3c2a35ff474bb5a9699d0134cdcc522c55acf2026c8416f13e57399539d00405421bad02d05a29ad0a49529789cc04e3cfe82c02}
\pessHexLine{64e254ca23b3cdc15c148c66749049065fad54a0a42eac0832a34c8a585dcb9ce40e42c67b2b6e2e1209063b191e6d2042e8054e3d53166959502cb63933931d713a7290098232cbc9689053da52845666f59bdc5b0a56269559521616d8272daf2047050707c432817ce096663204ed42cebca3479ea721549ec21b5df77c25950ee5cef34c2a35e58161314fd4fa8b94853159ee0efee8fc720cea6ac53459}
\pessHexLine{4c47e1c54e06a57dff4cea5c9ea8eae1385e9b0cfe4b5e89ade755ee268483ce3946bc2b9129b18c257df39acee9b774b64fe5877fa18b974a1778a4d7f3f6f97cce7172447dfe3084bc2c952504879450242336c61ece0060a0d81f6b7505050eec3623d8041633994c282bf5a2a825a3898438afe9e6ef7fa3f3294df21d5e4f810599f875dfbc9e4f3dc2cf24d93984effe4527c6c4004a18e8bcfde2e0a2}
\pessHexLine{1c5f6fbeff2bed7c0219f0d94de9298101fe9f44497b9ab4a7099f3afc0d037cfb23602dc3297e41722605f84d8361bfed187143007c4acb3df0e1e7d2f960436ba9e15ec4add26b80709a01e2cf742d33434f9fb9582688bbb39ff3320880a5229c594922712529325710c0c0deb148ad3e692472f93256a995bf23da14625944fe6930763d8c5d85e10407462d38ff947a65e2b046ad3e665bbab8f9ee1f24}
\pessHexLine{6779992c0293a4345981c49e55c80b915967eda7f421dd2e19cee7153de428e2053197cba222a9d7c8f0555c01201a619f6b8aaeab0f39d2cda5e94594fb2d179fa2c487bd1ce50e1438c3f58504446eca2c905fc9558cd4f0d99af8354ec4933aec644e2f75c613e70f46cb242df678719973d616d1d02402492a75603861901642370943a9c850270a99d90409e58a6c81f89a2bf1c4d6db3a37c08f2615d3}
\pessHexLine{5920b21011d90d4d7bee0af9670a2529e7d8e3130e859b9f7f71d476d3d995887d8a8b85592daadf929a4395bf2a684065b13448f67cf6e4e6e77f7b4d1237722e405085ef26ad4bb056d58e6cf429f5f138327bf2b5261e2dbfdc7b06fda1ee63a1744e408fa018ed084949855893d5a0ad53ec8644646feeef857458916c11b3663cb1a5d0ba88cf9c3fd48a227cd8cd9e8cab0ca935a58ef72cdf27097bb0}
\pessHexLine{8246a0c21153fae003d64785f0de6ef6110ad1e329c938472714f88d192143ad8639d0f238595188398659b795c9b6cce71eaab595f096f87a6be841d5cd1d4a0e6260e25cc495c2eab2b94b8fa508defc5f15619fbd559981d7365d9f0d75aa93a9f2c8a243e09d52a9f6a8b3a1a3629bd330c59a32dfa99215b2ef805d3afb08e61f905165207f5f48bfca1c27dffc50feda130f56a0716547836e65a85519}
\pessHexLine{6a705123faadaa7ebf5cccef0a2106fcb21d53ee25b993f8b65869f046ceb691cc24b00bf3123d118a74fd668786abeaa0670f9cc47255c0b857980bda46bddc2f02c1c52edadc1a9816f0bfffb1ddbb75742117f272c14481eb0fdc5707429d8a0099d7649cd11b42adf51d4ca6d6d1fbcbd9520d8792f612e5609298c95dd19d152e9a98b89f0277d61a94f187454aaf0f58e8fe175b5d5ef0683dc3de113e}
\pessHexLine{b763d0641899fc8eac717019e618cb8f3e46691b49c7beb00f48cb4951d5c38fdb141d58a0576c7c2a38490f32d77eaf432188845ea35f8d97ab8ac4c2a36eb4de5a73ea0ebd48dfd12bc36eed5ac3f558c76ea6004b160d79dc08d776afb0c89f030380d78dce990bfd6bb75d7343809e3c4935e63860d233cfa663967b26d2619873ead46c462a65db755dc9f43bcaccef41b00b6d87b31776a3c1ba885e82}
\pessHexLine{b1d8acea6958f04a59942174c0a61f982cc3926c74c89b9113226443699943cde1d268bd8dd057387e0f4f1fee75f63baf29a556503139b5cb02f6cabe67a6bcf51d06f8e376dd1aa1d10d8b964085570789dbf0f875b01b8fc69bd3a3cfe74eae078a3843f0f6b6e0ed0d3b5707a8975043cd9de055fb15d504315e6fe698c4d9af918b8997d5054d752bb395dc2b7294da2d4fecdd7ba7f6d6c7dd393191f6}
\pessHexLine{768583e2b03e3baa5f5ba2f79ddb9d150e66f791bdffe6db9f9a2130c50c62a7bde786d78fdd4cb3dd2fdd9efbc000aa26c3c7ed7a35d4e75de2fede7a59c003cb5565886f339e52e75a71d6853c2e2a9091817248d1bf838a3f4c6c549043efba707e25b6efb19235ea3bb5418c265fa4c5603473614986f54a44114478ac2e6cf86e06a249ce9827744437dfff93bd7787fd2aa4dc24928df9ec2db08ef702}
\pessHexLine{3cb45c3b11aa09ea0ee3b6766340779534e9dabbb19d73d9743660d332cecbc4f1b4fdb736295fcd186ba7f92718f0f4fab015c762bbc0e845df1c8f5c901ccfd919973861931ff3d51b9ed34a0c84d865f5c88996f27b3b2fd86697364f97cd13fb836f8a9a7ce945c87b35898348e9075fe3b17e6e0cac7c50d9eb923c24336ded701faf756202d59b6d6eec8bb38aa14f3f79d60d961e4fff36817dba2ba8}
\pessHexLine{5c48d52e5ee05f5dd085ca8e960a7dbeb9936efe82d05c700defedf9d0604d509aa701fe73c1355a7e75610f26bd9edf77ea0afc4e54f150af2e19b5e7d8254ab12d035dbbd45cf88051a6ae4f6eec2de7a80b790c6b4780068627b98fe84f15916e995c707a8d066c6bef5157b526482d59775539f2f785ff01504b030414000000080000002100c5b454d789050000dc0f00001e000000757073747265616d}
\pessHexLine{2f504553532f53656172636854726163652e6c65616ead57cd8edb3610beeb29a637bbb09d4d8f09b6a8b7dd20059abf6e8a065db8022d8d2d6e24524b52fe49da5b11b4b7fea0c7defa0ebdf751f6493a43d1b62ccbdb04c9c99438e67c9cf9e69b51a1d32ac7282aab692e139045a98d83a7e71717a32f50591ce7736da4cb8aafc4b2cbe8a991053e1436ebda7c5609e5aae2a14845214c1a459f5de2aad4}
\pessHexLine{162710ac2d264e6a154577861fc103b9c274281d1ac12fe14c1b05b9585a102a0597a134201257891c66429ae1543a28e4ca55064730bc13454a14684b9160edfe028549b2e7865e44912e51814de8278533397f52b2176d6cbde1ef7a26c3a2796908971817652e6732a9a1d5479faf30a9fcf3c14d17c24831cd115ebf807bf07c5de2c73fc2e503a91c2de1c5042e1f6b8545e9d6f440c8b54a745156ceff}
\pessHexLine{27c519e8cad1e3b728e7991b3be89574cc0bb879f33b8545e77de85dd18b9b9ffea4d58ab7fafef12fb8771a01c81994b0e29029f89ccecd713552da1417d7d03395824ac9193feaca50b07ad6dfe691302fa1ecc315f4a44a7105ab019cf4fb80b9453889223a4d1b2c5ac86282ae70fe56000919c009dcfcf277fb7a257925ab5398aec9a852339da72d1b7a6f2905fcfbef3f802b6242eb6e1b2871d324c7}
\pessHexLine{d8ccf2a3e86d55dc06bd86dcbbf9f9378e4617e83e9c02a5fc25a68f84b5ed58be45b4fb75ca7abb43e2a605c4fd915d17c56d3788e992c4a6f7bd08e7e5ee360966099787ae26b45307b60998fc177cfb98d13a23948db1a69a7f1f737e442e5f51ed91c97e40ea7f5ef5590386f03c43685817282c957781cab1128098913ad400f235a10e7220f68a73ab20d6cbc2616dd5f1a5e2bebdb0ee01d77fef49e9}
\pessHexLine{4f25022f3334480158fa8080e65815c225192d97a4173ec63f107ecac5e9a714cb21dc12f0606d7581c47db23f62547bdb905b6f130490088bb6db779d235b4dc3ff464569a0779c3a2567a00da83ea4bbde5be8b88e3c30cf9ba0732376a07df826f7c14835a74663e44238840d9b29ab31ae1cbc1e77e8e478c2f9b90e99185372325a97a3908053b80e4b4e56c9cfdbe8d4b129ef87c5f566911110d60326}
\pessHexLine{db78414499132c4603336e3f7467d6745aecfa906f4173b9a07fb35d6970217565898042897ccd3c4d44c98da5269667dde67e0daec5c2fbebaa53faff8675978ff13b349a8f9c84b29d921e7b2a6ebbed2894907f4bd1626b92eade8ce4e68a53d7a438a56ab410392bd5f635bdf43e43b4083e5d27e4829ee91c4e8aa66546a821f3a4d8177292930f04acbf4968afe61e210d1e6023975bc887b6ed7ac856}
\pessHexLine{9e0c757d511fb03492c065803a802ea88326ac76b536360721d14f1a06037238d9f3a515c5f20339dcc6a1dbf18048f487c1b44af04b8703d8145e4243483c936a00a95c9016c74595c7522dc895427e988483b95a6fdefcca7fb4e8466c4645eb0ff2d54b90fdff794dba3ec75d62b6297ddf09a3efb9be01c42a71206d87aa543372153544cf9f50d3d533fb43d39383d0f0e1b5e6183db7b647e410846394}
\pessHexLine{d9b53762dac46ce96f1536fd4e2e95e05174d71d43cb53c3cdb0098934492559eda98a6550294a3e291850ce525d34c48c86e6636d9187ea33daf6c159b6ba2007abf7097c0fcbfe4123f4935b9b0521d2df100c61d640478421f9a9c152d468462fd11103a88a0ffa5cc799cdf9aedd76eafacf98a1e0078a77f1cfca78779bad0eb370c8c80f33a4ff16cd02d301749fe8279ac96e606bc4350ea8f6e2db8c}
\pessHexLine{fb92a01c67eb3601ffa3db5c160d296a3818c07e5ce257d46b8e69d4819af818b592e255a5f54ecfbe46e1358603caeb5a59309fc5f69a3e0f7b3428d087a0747221ddbadf982a599f48b376632ff3fedcef4d7545aa91ee3efee6a802ad07405f0cb95ed22e9dec7665627934dcebe6099de2ba5b74bc095447875eee4fd25b69d94bde3b76e090cebd91bb832cbbe8740d13f4851045481fc807dfbcff0150}
\pessHexLine{4b03041400000008000000210057202cc19e0200005f06000024000000757073747265616d2f504553532f53657175656e7469616c506169724c61772e6c65616e9554cd6edb300cbefb2978b40b23d8794086c56b070c18d002e92d080cd9666a01b6245b72e3ec07d8a9d8793bec5176dfdea44f324ab213a74931348784d247f223bf90aa65d1551804aacb2a9e03af956c0ddc5c2d97b34b141a17d59d6c}
\pessHexLine{b929eb5ba6c8eded0a7b2535ae6108d0981b2e45100856a3562c471fbcc4a6436138ab6e186f3fb26d10488502744e3f0524fcee5a61cb8c6cb5071c5bc207634feb22ef59cb5956217c5e4002afe176a7f0e22bacde7361c884c5fa6027645f62ce0b1b70d5386c7a4ed654ab14b9ac55675cd20237a07c91102a4aef8c6b65fb82451441d8d0e5021e1f7e1c410941c7cee102fefef2f7f30020e3a2b0b082}
\pessHexLine{70d30990307f0335337949e6969a2317802f40d5a08554d7a275b7e701d2b246e87d9c724c0df4d1c837a34b9f7a675dc23e865d449f203025ca166b1b95dad65297c8f5f1b483b00766db232ba3df846a77e4e1c0d8fc8f6db6457e571a083d078b21a3b4739704806f6cfd44412509688e9db308b0d208af482fc87656b25d9a338d1a4aaac505d2e59fdfa0bb4c1be85d524d430a2b5f5e3c8a1c8ff2c530}
\pessHexLine{4cc24c77752a5de9eb21c98b036328d70735872119c47ce1a484e7551e074f41f39c92a08e0116c1856562d1899aa38cae5329aa1dac068249bfe7dadc6b30fcd742be9362d3690bba421f1f7eb65874397e301843dd55e9276c650cf63b6545b11e58d376eb243e8cdd881c74ac48436c52b9f14ad2529f5d6952b839d5d8cb566a421ebf7f238d4ed5993f9d33e6365559602f51c9ee114a61ef4767bf8887}
\pessHexLine{60771efdc708656fc69094349c602e7bf314b38a9c994960c6662b9bfd503bed4a3d20eebae282b5fea9f014382d7852eba14cda50ec0d4877f0cb74f6b9c19ee5c423a64f0d9b00daed9e4fa0f656b3b74afb48b59b2a085014cf3dfaff00504b0304140000000800000021001a71127724070000531900002a000000757073747265616d2f504553532f5369676e6564426974436f6f7264696e617465576f}
\pessHexLine{72642e6c65616eb5594b6fdc3610beeb574c0f05b48d22af1fe9c1cd06759c140d60b48113b407632b7025ee4a885ea0b8de4d93023d14858f458b9e7329d0f66ff9977486a4de2bad83a43ed8121f33c3e137df47ca4916ac636e59f97a11473e44499e0909cf9fbe78e19e6749ce7cf97d26823311c930e132f22debcb2bbecdb382cfc1cc29b82fa32cb5ac83fb9fc04524b960316c7016f06b16af197542}
\pessHexLine{b684225aa53c804524c1cff87219f9114f6501d89b445b1edc172c88b6d88753a394495eb870ffc0b25296f00223e13aac17cacce3489e57032944cbca729eea212fd922568dcf45b6122c694e6c345b56c1a597e52ac0846d2fb9ff84e73284e3e974dae9fb9a3321179c61bcd44b03ac802f693567bebf4ed631c6719e051cde6c208553b8fde5cf9fc0a6c5aae709d81b1ead42fdfa17be06d10a3b593939}
\pessHexLine{13d8f35594423a81530bf0a70c9eecd929dc83cfb167865d6e21790eb6cbaa5dc1173f4b0b0936e6e53beebbd9f21b2671a67d043f508c13fc81876f872607d17584a1db591c808eeb10235c0a5e84e4fa744651d9afe8013ba6b8aed710701fe7ec316ca2eae4dfe5a94fa9da80cec95d6c4c47c7143c46140e847c3281c356c82abd83638f5a6387c71ddf3d0d2c0874729bdbfd60c836769cecb61d642907}
\pessHexLine{af42de252fd6b1843715de34826ab080b6ffa069cdb264c833c19336763daad50e7ac30d3e4ee1216c262350d6d91c81b3ad4c176503dcfefa3b689c2ac3dbcaec59cb62481d5bf44e18a681e1021b0ca0ab663336c02ee3464732834e296cc902ab8735439dc12042cfca72b4fba54e719854f4963f7189fd4a67f566cd943118768859b807d112b62e32a0c4452837b86769e98bc705c77aa0fd5dbc467305}
\pessHexLine{b236b268fc1aae7a313a258da8701cf836370fca7f9bdbcb91d5982a6a47055da499ef118a3b789d4e9cc1bec391bea3c9b8dde391b927cdb93baba88a6a80c6f6cd3f1a9d7fbc77fec9e8fc07663e2ecdfb918bcc0144a92b78b0f6f9c54b076be40ffdf2e499e4731c2a367015060e84cc819dca4c24ee69b06f6bde07aca27041064276cd41156d4f24b670009550b82b2e2f8ac5132cfc59078425e07434}
\pessHexLine{c68a19ae5dcf75526a40861bc7108f27c51ae1f838cb62971e3d96067ad5c685470b909bcccbb38deea0c478c89dd5fa957d9f155851edc81e7ef1487bbdda5d5794d0df6a4678964a6dd72a30145fae0587975ca0d6865c70f491c774de50bc44bed5c1a47cab88109f9b44a86999ccb89a4b6d49264f5513eebb60e9ab92ead404ade658eabaeb0068bcab5d7faa5f94e749b554d556d1817a6b71820e818d}
\pessHexLine{1c487684b4fb08d23f7e1c4ecdf9c31ec2df8a0e65e8b1b18e7a1540ce262ecbf198160c316abdc0c6da46dc1952ed69eb098abcca851891c843c3a1b5195da3d875d2904976778dbc6376f5eac75551f454117d51a3e84a5f8e8d8d8c37f432287bf406ec50d22adf1d9bd7b54eaa55f4d4547ca89ab2fec64337616d0d15ef23a0b22e43512ba5e6409fdef760d86cf53092aba8007705f700931d5e572eb6}
\pessHexLine{6aa3062bba4cb7ae27cc864d7497648117e3f90e3cac78f451806a265a8cb98747dca5ea339d1ee6221495474c1b2d6b6f6ddae494403056a494762f177c892dfd0dae7c720d5e1719595e3cfd48be31032d3099edee55389922e77c2b412ce35222f05e8a00a574989311334ac446ce459e6625c760cc69b0f81cd64594ae5414bb0ecc58ff1f8fb4cc5aed0f62d846cd540647b03881337d48a0c2b0297106}
\pessHexLine{7c21331cda5033a2ab8b08af6325c57505cd0c73138697a0e55a8b14cc1eb50b72e216ebc45c63d611a6a1a7513d475a3c2b75da9da073cd00a9aeab84493f046d6d8363b0e92d5ccd299adb77ff280570f0be86bb8b981bba743a0a6431221cd2db77ff2a1b9ae64f092dc8478f4c92638e086051acd846ad4af553e466047aa5016eb6964a7e1c35de25de6aeae2203fda8d62ab6762f06ae3759346f0a484}
\pessHexLine{32855c5ff828aa3b89d868fadf4fbe768b56e9e4f6e667bdb6db9b1bbd55ce0e31c3debf77d127357fa88c95b73bb5633a2c5d472ab94d01da31a6d4a41135aa85a4684a5194e2e95e7d5dea00344504cdcad3acf2587395c6ead09dae298c7b6e762a286720eab98a832ac0c832c1380a6ba45757891935eb32a7770cdb6c2cb21bc1c74d78e29121bc1d78f8acedd1079f96a5882c953315d0db9349fada33}
\pessHexLine{7245357a3f2a55a9caadb1771d156b14632561b3fe09cf907aabe0ec4e4d4fdad557576e6f9c01893d60a1c9d7582806307a546d964e19917b48bf8eca3f4774fa2bd9fa1aef7ad20c6fea5e07422db93330d0d966b9cab6794582d6af55047869a20f59d89a244615317f5d76a1cf5fc57bf379b3065ba78456316adb78799fc267ba17d39fae64486c7ae7cad28785518037bfa8742a9042a8f217850e74cf}
\pessHexLine{157ba4bbcee7c8b71ae5c56c845ea1da8b7979164af88a75132fb88f2effafd4fb2ca75b727069bccc502e3e76c2bbb9eef81ccb7a95d47dd91fcb7ac79f22d64edbdcb23084f17f44fc07504b03041400000008000000210060a438ed160700008819000027000000757073747265616d2f504553532f5369676e65644b6579576f726450726f6772616d2e6c65616ec559cd6edb4610bef329a6a790b5cc28}
\pessHexLine{4e4e6a14348e1db4a8d11a499a1c0c4159912369618a24c8956527e9ade803b4087acca587f6097a6fdfc44fd299dd254552a4a41401e28bcdfd99df6fbe19d28b245c46e838e97212c900e4224d3205e7a7cf9ffbc7327e9564e10906498859db89a7f21ac3f30c43190885a7d7182c954c62c7f9fa02afd324c711d85b390666e7eee117f0bd50f20a416452cd17a8685b04c172b18c049f81640a6a8e90cb}
\pessHexLine{598c215ce20d4cb364a1d7426d4b08c13c9101c244aadc87c3bb8e138b05e6a9a0356dd8737df73bbc6107ceb364968985e32429c666ff85984458d9abdeda587e922c6325e3d9b1548fc350b2ed8e93a31a27a9b67721ae9f617082a99ac351bfdf6fec7d83225313142ad7bb7c80a270082f4a7fb23b79c5239039bc56d9125fc334c9805c8437982587bc35c9441cccb5cb214e21486295c9890e3abc5dc1}
\pessHexLine{006e7f7eff13b82b94b3b9d28f7f78e05ad903200f5e62002bcf6cc160e800c8a955eecf509de59313e873ac63fa85518e6084395a6199277c4276b3ca7887d2f206b93280a7328698b4935a68cf845f849e45bb311cc003cfd8e9e70a5370fd0a6c5c9f22902b701be9f331e6b8920c6394e779f0f0dd7619fdad67728c08c1e0265109be2372729a613e67330743f6cbbde43f68e31eb8931bceae0cd1f3b4}
\pessHexLine{b79d67fbb5b35bad1061684ca846f57e971db471d42e3b4c62847123a549f60cf365a4e06d995393b07516c0e8b95f95ea38049624c345051ce32b112dff373c4cb8b488bc5884db5f7eadc2d79c69c0d1aad814edf948e2c08adcf478a8c541cb01f2bc135b6eadfcacf2c26e6384a7a336b921f9391127247174031775b37bdb0b419bde75e687d46cafeb89771f9798699edbf4dd5ccde3241833b01a10ea}
\pessHexLine{7bbdcebd7b5bf68ebc8adc567096925b77efedbc7fb4f5fe7d7b9f4c1b3379f6b8e7f8d4a896019ebde8119a7e330f27df2a1cd1d140e494b439c1ad91c00a293efcea91c9e2c5bc57a3de5e074646d42688c803b5cc103442ddb2223c58cd3143529d2c4d55bc6733f8d0600f66a44b743c33f03535c24bbaa2f3e5e2e566fd6daf273893cca3dc14fefdbda0693e432ba4e81d5c8c60f808fafa6f5bcbbd22}
\pessHexLine{463018b0298a4f94caad3ebd7e007b948a317eb29404a7aae5ddb699a287b862e0ed873f99adeef58840a96547d849f63d96e447829ee2db0f7fed72cc3244840a9490912e6b6d2aefdb4d52ce7b3e679418b3a74ffa9c535fa4347b84f65c2773b96c1241519d9d56ee9213853d7ad164dd6b2966f6a3a4636d5e1b134b858bbc3dacde7ebc6b3cd7723c6363955febdb16a3c32d3cdac48cb95932a78ca952}
\pessHexLine{35708ce52b4aa74e574c79181635a995eee2528389bd18d7e66a3befeec5b9857bdd34c1ce3030415817e57c0db9cc7093d07e33c6ea2035d8d564b9ee307b0583ad1b1b60f6369a77afc4ea1e42d20ca7f2ba4766afbd1d5901782d02d5e1f998079a158c7916a9c396a79ffc23605b0326b12c6187e05a45a891388407f0a559a7ba8a671451628bbda1964da3cf942c6d7e992d0a74999f8f9b26b49c9e0e}
\pessHexLine{a20dc0989d29b2952c70269ac90844ca2d2ca4b71c92f869d3d2944d93c1e7cac67e896818fc0952d290b865d66b9c1cad135554dd388de825985e7ceb490acb041d2749c419e229bc1cc3d7f9b389db7b046f52b7eb86fe42a44046877e1e879eff46a636dc44e9c5a05d5a19da77b71f637ab3bd6477cbaf083ebfdd436d46686d0a21cc30c64c44f20db17b71b2a34bacb9b830a1c6be610d3e063d0d81fc}
\pessHexLine{b353a8cd619757a3528ed61b943a4ad50d8ad0e54a71d5b56aab9702ab1fed5aa3cb74a9ee55140034e4566352fc642bb890f3ea4acbacdc18936b3a4c8ceaf332f5896f63c5efb3a479b1d819ae12e78585b6ec18d9d885ed15092af678abc06c093eba7c70003456e993c31a2a79c957e21221b43ce951a7284fa03d1166495a39b1139d5a533b34f7066455460d8d661b2b2f2acd845ab913ebf106da2ed6}
\pessHexLine{00e65ecef911799e0423f3c9ea5c643c41818879ee3dd44d5c3f93d8454ab3f1fa0b1d7fadd24a6836c831bbd2635d5ef9a8a73f62956925c1188ef95bdfdbb464add4bef00c3abfc3151cda966dc361734a0d2deb64d9863fac8ba3d139596601fa56dd31db9916720d642292ca692f2c72dd9a88531b085ffba105b8e6fd92fc5fcb62233c438fd5db2772c6df31752db550a4bdee4fa99f2872c638ba01b4}
\pessHexLine{c2b47de1665d6a25c210c27a239d8b2b040ee59d8d5886eb396a7758496c61f91a75c292dcceeb3d68e341223e33c2c0528393cdac99cd2fc86df5dce2c3a6715502b6f3124b59f3a19998aafac2525f9d1d3e067fad816ab185356cb305594c3b56cd08cedaccc43f96f115127c5b63e5ac9bc15c8d402812bd39c95acc6fe46947b1d4c751bab66e52254a8b96f74ada89b50a810e44d8475b38b539573b52}
\pessHexLine{69d8b69fd45f5ae8c22c7b9ccd88897676867ffe260ea292696d0bf3d0731c6e57ddff9cf80f504b03041400000008000000210060358e72af0700003c1900001d000000757073747265616d2f504553532f5369676e6564576f72642e6c65616eb5584f8fdbc615bff353bcc0304a391477d7c7451444a9dac29722808bf6b050084a1c8904488e96432d4905b915457bebc5675f0cb40172cf3d1f653f49de}
\pessHexLine{7b43728614e5ac137b81dd1dceccfbf79bf76f2693d131158e73386ed2640b4976904509dffce9f56b7ff9ea2fcb2229e34c94c9d671beba13f5412ab18676af12db3291b9e35ccd3ffbfc19bc4ef6b98820c94bb11705843d291c5592ef6197e44929e0982bbdb1924504f2208a90b828c759465142430fd4715316e1567f847904d9312d93030ae5bd70288412c58380b2927f50f3adcc0ea9c8445e82c8b7}
\pessHexLine{324269caa950bc3c96104211e67b413459a284cf7a422954a998359a84521fc43c12b9cc923c2c6501bb54e2df28794814591816442f1f50eb631ea17188042a9394a03aa30f242a8f8c7936bb8d4432e53bf32bc7c9c34ca843b8151a648dda3f100bc789c40efe9ca05e6e05b7f0f8cf3733704f3c7a37c37fdf14f200b70b98bb2fbbc96f69eb1c6e66f0f89f777082c77fff0fff7e01133b983bc3232ef0}
\pessHexLine{ff3a29ff2eb650910c3df6e5ee15825ac1c971ca58488410ed221641cbe9bb96d3f7e0c634bc46e1d50cbe6bd9d2340dd92a6483621cc01fb725a729bf942464818a1bc13c17b0f840dc074aa43b4001f1c9bfa13f2f8d3e9a531046916d560d8d31ac1756c3e7e6a34191fd874b4b0d6e5ea07eae6d3d734676335f355976263717fba1dc5eeadc1859cf06b2e6f56c8c31f1991680b1f014c3e6970d9b6bc3}
\pessHexLine{60d3a06d450577ad60e44cd8a27d24ddb32cf22c54391aad7deb330d31389fa2e18bcb1abeb8003d71b6a0270fa6e8b2bdaeb61c979d58ca948cfdccad7d4c1a16c3bf86e4c918197d48e08f31260ed35d8004173cfa162c4213616f28c22aad3b0af00fb2422601fd2b927d8cf2370d854c1289198f6526f6a12596ec217433b5b924facc46c6a0460c6b9fc8baa38d43cc88317d76b6c4154e2bcce920f3b4}
\pessHexLine{813b22f43abf43743c136ea87cc018796c472623d24a6a36fd3e1447d3bc7d8dbc374db00d955010938eb5e6835a5b58e1ae9f7fd24adcc5357a532c2bf8f9c797a3dcd5d17610ad27e97e9d6a04ecefca528cb39daa10727d969437bf80eb6158d9471957e798a1477ba3f4c9296dad3d3b154a0d3dbb99f66d1497ec7a2758e8510368384eb0d337205225fa18682c7f23299c512fbbfa8464d6ade6b8ad7d}
\pessHexLine{c5126ccb69d983b1fdc3efa1bbb0b7d0c2021afa3f38ed1e3a94440cd006f2440d24c4ebf76ece656913e49a6264fffbdda2cf60b4501bc7c0b4edc68df96e3a47617806e9de7c34b6d7d42861948ced03b1bca6b546134eb94d3d35d9b4be94857b6cb68e431bcf52a555ef8d43b11bcd6bed41b501ae67f93b83caa8368aac51a23ef9d83b2d376a00564fec0de2bb0d23dbc1a82edf722f74addd85c8b1ff}
\pessHexLine{245053b1d389995c286cdb53a298d94570cdea6e63ee1eade27d1a1673a327d73c26123536afb095f9be58167b6328fa0526016d62a0c9c84f739963170a6e2aba844bbab4556facbc292b67da4f6b7cfa04ea72d7d3255d3e7bee3f67e326c9380db7c0bfc1678c1fe8aa528dca1d491f1bc5ca4c35c91da97626b20de9fe18aacebab5054788c6a6c2cf0e053cbefd3f359e1e9803c216f4f1ed0fbd161b5b}
\pessHexLine{514bfa9b33e99a7b40f5153d1539854e2731def878ebc91509704d09b792b73e09bc9610904b58193097385c7610519aa2b5959968dbee518c2de16a1c76ab89507469dfcac0171e0ed84db49b7497a01b0871df2372cf0a5d191d88daa5d602d54760754b8f36cc8cd1f1b26b57ee067dc911499edaaa2ca726571e9b7fbe70bf1e838beb1f0ddce74f04f7f987825bb042cf27c025f352f1545c71f7a7c1b5}
\pessHexLine{58d3abc01cfe16270a76b2c0469e321526666e44cd25b9bd615fe10184095dad3da0db7c58248a1f0244aa1f193c879f01e8b1222c206c5f0aaeac87021f5e95f47ca11f02d4e80aefe1157d9b1ee969c0c1e415d28d1ff26346af0fb2d02f013a0a35c5264993b2f1016fec544f99d90a57c615d5bee55facae0e7508f41281a764ca5fdd4edfd37488a162f16a970abdf47cb4342ed6f7985f5c9c74af9f55}
\pessHexLine{33eef80abd72f3acd2759c16f4e8de38bc65d46fade9daf157fddd8f23838856fc514dc5898de5a00570a7a2c5aa5cc324a4236139c0b4ad32dc0ed8996861654e2441c5ec505a58a13f5eadecc4fe9e800b2018071c9518cb56efbc83623d3dd4107f8b0b1d8dd6e34855ae3fddb33badade1ccee37e928068b5609b4ee854fb9119e4421034e1813e1cedd3d191c1f3f461ba6ebb036fdd4b1a087af71a147}
\pessHexLine{6ba88a53db2ff6bfda51595cbb9c448caf3a0f7e371b0ab982deb3e71474034758a09f73905debc0bab1a0056aa6b0cac50a165f6a5c4e7d4769351fa8b3e0da465fdd7549e6ac34eb3fd12facb0497dfcd77fc1ee5e8849c7dc3a567b4bf41005ed589f204d24bb5dd09e241defba6f8d3a7cf48c394e4a1bb76738f0a6ee46a645d34eec974a2ef32c6717224a5eeb99dd17dd687d1ef315b938e21c7947bb}
\pessHexLine{4c439e6c6d037e8b2255cd3da99de8cc6fbb5febf16dea3c47ef71935b5a86ba2a58af7d18ea9dc16d9210191d964e7c036c74c7c74df2f9e9b4743d24c67a3dd210f6687ca881d683e00d5a1b58be37f1d08730ae3ffcaad146a8b69e22742a409f748730b79d3e6d277939119e93d1f9fec843f5d683c374c7b1a3d377af009391fc362076a9e308ac2be307fb5f00504b030414000000080000002100bdfd}
\pessHexLine{610aa30500000816000024000000757073747265616d2f504553532f5369676e6564576f726450726f6772616d2e6c65616ee558cd6edb4610bef329a6e8856c6546b2e4dfda419dba450b1869001bedc17005feaca49549aec25dca92d3dc8a02bdb6e8393db6c79c7aef03e421fc249d5d2e299222453bcea5a883184beecc37b3b333f30d1d323f098861cc1237a01ed070c662012fbe3c3fb7bf67b17f12}
\pessHexLine{53310989a0def9f9499dd0391d47c497a286f1f92559cc182757a00539f1046591613cd9fac8f818cea820b113c08846b8daba41257003e65d7318b118b88202273769181713c24926e3b188532e8045c112d8086631995396707c9a93988e282a27914651e034e2224e940fdc966034c6773e9911fc1509f42f742234c481721013b2ee02241c9fdda5da8d9210ed784e607096c41e410fd83876421b9eb34c}
\pessHexLine{d5a773cad11eac0ee4b17086881c5fa21907b56848059d13183b82d8c6d613c3889c90f099839895a8be484d180643a7a17c25f91e2762c866f298103a8baf89130b973882c37657fd18864f46c0021f5e457008773ffdfe1a4c8aabaf68049105e675fad6d2afcc083e856b7c3a968fb6e77071e2fb700d34451ac5844f24d6758e36cd10cc09aea670a4f4ab68776ffe940fd38e0c290bc9d8b97bf3974c1c}
\pessHexLine{8e39752583cc6212028f983754eebe7b8b2017cb19f9e475d9dedc0912c22b16ee7efe15debdb50cc01f738e9bf8503aa85ad8121e4c097d0ca32482610906fff72c387eaa94b5993998d21d2a2325b7713fdbd21bea7c6838c31f66411bca7feb4744ade12d8959c38d1c420adb454354fa198f828638e9cbf810912a5ce234bbc5341c874af2bd8397fa8822a8a4f3ed38139ec2648a2aca00001d419e40f2}
\pessHexLine{9c511ee70a06aa5940026c0f73f9c65d2280bb946147e11c025ffef3374c1c2c362ce043687304c35d674895c079e279594990855057225d9677029713d281c955c9de4be585c4570ea6099faa242e36b2a95adfcfb9ebd439693b405faa255ae7cf952ed680b1f80be613787503ab645b805f4c37dd4b408a28ec5e4f67b4cd05998169cbf62ba06bc1d18f6b6fcd67547c473c9b8d9e3b0231cc6df801cc1b}
\pessHexLine{d892b562555402c275d92c60db6a480edce8818941f389477db206821114b1e38906f5be85a55354cf0cf6d78048401a6106166cd7c20cac668dfe26bf253fe055d42bef5830a831e7e3460506abdf914c163720ed3621edd6df462dc8de7a109be4761f7157fbf73483723b8f307360c1fe7dcca0dcde46339b12a6d75dcf9846c19dfb0a1ed4fae3b388d4514b5ef043e931df58f6e6aa3b60b9a2b91b0bb3}
\pessHexLine{dbb7ec5415cdf772f6c9f05dc602e24472161906dc95f819fa442ebbd87811c67471fd0c6533f6300b8ad8235ccb1e1371c6dd53c572ae6e92690377e1e8b3a7ba9315d4b0c5de5cad3c599d549144f9a4255f4ac72e5362a4c8306d6052563bbb0a8c8a07419d9c8aca5d186f48ce03ab99cd56baa7bad2b5d26265d7b772c652275403ed656eb093356365b403dfcef4229f2da4ed4edaebb349a992355d6b}
\pessHexLine{f37eaf657fbb65bfdfb23f68d9df29eed7e67db755a2d72ab1dd2ad16f9518b44ab49f65b75562af5562bf55e2404b64a36507908c9129fcc42367171d4cf3dfd287d36f042659b58c6565812ebfc942f6863c73ed2468e37859af85e9a3be183ac522099d317e062695b7f29b09ab7c51f2afa38743ed813cdc10bbbd1e702483d5cd37cb8df3cd7eed78f3de834cafb17f57d9ad1164b9711ada08425e26d8}
\pessHexLine{9e1a47a1de7d88a65f65ae0da71d5899cb03ab7620ec3d8c9b77ef49866b63cd43b879af3a9a35cb0d1e35f634117396a8f5bc5c4a57334fea022d2f57b4bcbfc6ca39783b152e1f4885b92fca850d4cb8a788b04cf366a1b8d3145a27c4a555cb8899ddff1c21fe6f08ed5154937ef8ca5ac17cefc961314fbcbb5ffec07ccd52028046226630297c2fbb54c87dec36e3f8241e63892611dc1640e41f216e57}
\pessHexLine{13a6a5b5f5c7f1cd15607f97281f82f334c0b200b07c1f00afc6831cafc4b04327084a2c2b6ba586480b9147b62491dff4f7c57f01504b030414000000080000002100b032e8546d050000411200001b000000757073747265616d2f504553532f536f7274436f73742e6c65616edd58cd6ee33610bef329a6e8a176e2681b177b71eaa27f7b28b05814c802bb40900ab44ddb8429514b4a8e95b6b7a240af05}
\pessHexLine{8abe40dfa1f7f64df2249d21254ab2e5248bcda97bf0d2e4cc70e6e3cc37e3247a5128c15856cc949c834c326d72f8fec5e56574892bb1f856ce73a9536e4ac6bebc12bb4c5b710d95b815ee90b167671fb18fe1c54ecc0bd481b94e326ea4d5292e8b34b7b0d406665cf1748ec789302b0116ed33f67a2d2dc8d4e6a648444acae88312b4e6641b8cc80b935a98e97c0d124de922cf8a1c78ba705f6fb4d944}
\pessHexLine{ecbbe640bc2bb8b2f052f0f4130b5b61e452762e8de00dead49e35beda119be3a74c57b0280cfde77446ee2a0e4aa6821be04ae91b8ac3c594afd166a6640eb9e17897c5ab230c4aa0bf05796821337a8bf72f8d4e9cb841908c955b01c2e185418e20d51891b588c1c2d9253fd183889d3d632ce589b019c72bc3c37ca32d82b745c7f94c09f8f12d4ce0759989939f195b88a5f7fc8dccd72408031499c05b}
\pessHexLine{b8fbf5f7eaf36badd510f75e4a3cf65b87cb7fff84bb5ffe60003fc1d5f5084a0bd32f6050da117c3a74bb3b5c5e5dbbdd5d6b1726137754d2c269e13e805c02fab1c36d8421755b803b3918984cf73c26418b77790bc34a78e04c9be87c841f633885b13f11ca8a07ed0d2abf8668b0b6571eda63e89c3622f106e22aa98e2188715384359008a9333de88b06e388ce618acbc827232a92d929cc4ad492e9a2}
\pessHexLine{70e544b22b910ac395bca53444b91b34e5c04da522bc2d56095c756eb976e794c188319a90eb007cb0dc587ad856b056929a5c97b539f01a3a55e59edac8c1109156ece1a3e575ade5eae4f30b7f638c85e46cec234e05fd64788fe1eeb7bf600c27a4192991ae90454ef1a85a0fff4ff07780aed6fffc0d6b24265853a0e8d37e49012c82b9b0d5bac03da8c7ca3f26f01c4e82a44ec48a37573d812d475f44}
\pessHexLine{7f0fb217e5422b11baac85e13247391838344f4fd970eef8a74559813e883c12b920a83ae9723e8467300e228a043a2e3a7ab151ce37820c0c59878afa441746675dd16d2f6b29a40c24289fe55b622ae598caf3d5d67d7e86e91ddc1db25c9844a6ae7bc6b3b2394164e746706a70b14b797cb023af4381f86caa1ff8b82c45d2960de54c613f863f0f8a791fafdd1e7152036c33a7b981abb60e79e36a2096}
\pessHexLine{4b5f71b0b609f28d8f63ceadb054a2fdb5d8ae3d57c9a1ee7c2191e8c4ed53ef733e3426dbec56576331c33076b655bcacaf58288a76cf1975006c67d8a0273987c3517dc1a1964bb67e2dff723eb284a2714f1b608e7996099c63061e6e259a567caf330f5d5b5b41ecee49c1aa9fb413edc267d9131920cc9d040957b17a31a2a675e2a78b1d9fd397c89649f264d575f1d8d2bae8adab0ad10fafabfa6da6}
\pessHexLine{2d96dc2fac2a9d28573c1883bd2cc910144a7fcc8fda77f18e7e169cc15738190b011a9958c8d53a079abc2d0ede0870428e3cc79d5ce284ebc67999fabc251b11e0f4db899a6683b8b27334f40d6e6307d803c143b0b6f2561c748431fc009b7b61f273c47324da4d9b6c7ba6874d7778d8b586875b6174cd26bee21c2bf53428cf2a94151c0af78bc439ce4243edf0dda832e447105bcce7e845337ff4d1e3}
\pessHexLine{71820cf9c88ef574ef7aa66fd071420e0177853d757396c3b20a806e46b9985c6a257c6384627f80490ede2960eeff85123e685df529b9eaeb3960b83fba786f4ce5cd3dbcf5bede34cdf1bdbd51629957435b8cdfba9eba0a0887a673988441c2cfd2aab96570746ae90f77584d1e4775ef81aad10d34e265466d066b136da88a22797c5e9c0607e1b18fd74775c793a9a787f4be5aaab02d18aaf51ecef27f}
\pessHexLine{0df860b66e68a80930527a35f651f6311336356c2bfbec19985ce1b8b18c15d2e92b8e41e2b3a0b5d80ab584414a469ac1127f1bd328d0fd1bc47f504b030414000000080000002100cfa395b0730700003a18000023000000757073747265616d2f504553532f536f7274656444696374696f6e6172792e6c65616eed58cbaee3c611ddf32b2af0864c343466968ac78911c740108f7d81ebc5052e04828f96}
\pessHexLine{d823aac96193339293ec82c178170401b2b417069c7c41f6c99fdc2fc9a97e50a4c43b521e9b0059e8c1ee7ad7a9ea6aeeeaa2af4410347d56c99ce4aea9db8e6e7e797b1b7f26f7a2f8bcaeb77d73b2fd22edca4a66f1a76997c69f4bddc5b758be487493caf68dd4d0f6f37bb16f6a2d56e478b4c83b59ab20f8f0c98f820fe817b5d25ddb634d6da82b05add916caebaa921a745448439fb652e8207821da}
\pessHexLine{8d20cd5a5355e04369f132cd85ea9e88577d5ac9ee403ac772eee51aa1839003addb7a07be20cd3bd053c5e6d2afd694522b1a917650be1507929ad675af8a85e16f45d7b70a5b52357da7296d05e5a5c8b7a208d24d2aa1cbd0e9ba6f73e1847e89151305b3b583e856c2c2af21266ddbd4e8808d30ad3a04ec1236b283d1cebe31d36bb0ac25af4b63bc16699b97cc98d7bba6129d8883271f06814a774237}
\pessHexLine{8883cde7ad11f6e9e07410bc46fcd2ac12f49b3b5ad2578746fcf8774150883539c521ab5dd21d3dbcfd233dfcfefb88c2bdc602a793eea2e11f2d9f07447b1def3813ac88c275af684f077afe3115229785b0d2f6f4f0cdf7c69d43140501fca95bb1730a9346b4bb2bb486ce3e235047f10db3310d9b61b03618624526949ce902b3beac0b02e95c9f43f2c4cb53ef600d3207fe327d2da8e447635ae39893}
\pessHexLine{c146ab037900c9556133f44c995246391464546639f3002a1a059852afb9762a91746daae067bd4eacbc44bcc25a2f982b9a5dcff25315f382eb0ea562ac4b23fb9b4511e2035e4b5aabea40f736760b9aaac1efcac92ab9ec9fd05780b6abbff9f28d09a86674faed99ec0d88e4952f1b863a8577f48f3f2399b0ebb774bf626f54ad847d4ca6cf7b5a2e117d7c0106d8906b97d7e736f85c800a08da212ffb}
\pessHexLine{05675954c0c1601113858e7f046fbf9f686e1f175117320296d664a401d8996a60dbc646b0df40c8bb77bcf3f0ee07708f1ea60e78544a55f4a61530d91bd995c67f252b769bf347f75ee78ad28eec3e775040022cb204a1b12f4fb5d0232997e50c9232cab4176351e34033c382fd065848e45a9b45a38e51ec76fffe3757690dfb68731f739062a95e0e327c39ee9908366cda4fda0dddb47511af11fcb239}
\pessHexLine{a13b9cd3696470449797a9c2f19322c27b63d8fe740b0584c0f3d661d8d27d0675fb93e7e3bed8a316e8e1dbbfb8c25bd0f0072e3f7cfbd7a3d775d6e1b061da1268280ff86c41c0862349e5b948d7217709e7204107c07fb448e67e6ccb0b9d81740116a9f2ee32aa4bc538d5f117183a1a876d8ff4eb51fecd77ff47f1ff0a8aad765577ac3f34e0529c7c03af18712a55143f1dc8a5eada9a4af1ea04b346}
\pessHexLine{42e80a80ee41b08a8ef1b234c8e4630a9ef923e68bfa88b0e33029959f770accaa3cbf56182b6953d519ce224662afe4ab5e28a1b53983ce4a808f8fc44e6d97aac075746d2be1aa41c257ce7971b05e3fa3bc5fda47a743c97b0bc74634c6d3bf5b2e8f97878304861d3bd49a8236c3c360db636098d6e182f76c65a9896c74c3ea345c61c66772a62317b5135d765e198b5662184fa6d2ed98369de406b0e9}
\pessHexLine{33436e2d2a5c2fae048391d71d612bd612d6cc8a6bb957ff2c598c051d1bbf0d0f86bf7ca213a3a00fec47c7b0561df7720c6df886ba900d798a2d5f53c0586926206393cdede42830dee5ae59e519528bef6309dabacf7feaeb75dcce86a5d88ca2b082c2f091f8717cd0108c5b19e6277b5beb71b1bac1450c17ac82a739775789e80dee526cb5a9db257d622e5077583816f7f26c0a34236463c55d71d718}
\pessHexLine{14bb5b0eee5774e0ab064d2e05d841b60e3aee6a63c6628abf839e1c9e4e7da271f1bbf60ee24df69710763a36029e73f157426dba72c0f5e814728cee70678ec419b90a7c870dc71730afc18ac4a43e63f87573ece513ffccad63ea4e0f7fdbe61e1d73fd68f0f8c86b2bc4e4ee6420372d627ac933fdb31cb88a09d730f3cc305a2f67036a8f26b95e9beac6d134281966b3593eae42cb05f3e3a78bf1a5f4}
\pessHexLine{7d94cf400bd317f6ff330341467fc7b7fe5fb3e9e709ec2698c782c4c2673823bb23e2b82e40cd21610176e75eae6670f2af1c8a97e0e08e3bb2adf045ad6a98eb5d319938e18ede9bfaf1a93d078070fca2c02f96816fbd92308fc99743f210e35654c946d85edb994d13eecabc44bb2ad85b1bd9e8d8b75cdb09c3d1fbb8d84b9c78df45b48d302616620f20a48d1d03241fc943864677522b03bdb76dc57f}
\pessHexLine{3945473750edcb630f7366cfa58ab6bede51c76fff34adf3a19c877cf66a5d57851388e7f60dddbb61199ef34b0696c5a5b032c7817bef57b78139935a9b42d49b4471f067ef4f568b14a36926e443b892c1833184606fc9aec8c854a0b4a3d244bbd19f364d75b854c1fe38866b0f6fff001357c1782836dd9cd1c657b438f6a2c7af5e3c3cd8bf619cd99e86c0dc1ab753ffcdcbb44b06b6fe9670bc819a70}
\pessHexLine{bacbe73040809acbc284646f472437f7580e33e3486f808bcd7f167b1b69777331783b7d87078340caa00a7c940d10b6abb31269da3a134976dd9177ac605b3217cbf6bc69a18a8d4a6d2e01c3d90ef6cd33fa093d9d1cf2e9f494372385cff54c0c27be5cb2230804c8e6df1eff13504b030414000000080000002100051d96225b0800000119000028000000757073747265616d2f504553532f5374616269}
\pessHexLine{6c6974794272616e63684275646765742e6c65616ead594b6f23c711becfafa85b4845a41e2bc8812c05e146166404540c736f823cdb9c69721a9e97ba7bf458e4100481e1057cc825c7c03904b003e4eefbfe14fe1257f5635e2445dbf10292c899eaea7a7cf575756d56c455ca83a0ace6a98840646521357cf6c96c369e693617a9d0cf9ff3b88ab42872d5139b329da4623e9ee42c7d56428d3fe72c1dcf}
\pessHexLine{eea50e823fdcf2a7b250fc0edc1ac58d8e20c859c655c922dedbe6b5647994bcaee225c7f507a311bc4938642caf542445a97fa3e04128314f39282dd1a24ab214e6661544689d66b91ec3e82088f902aee10c567fff279c5dc0d1f1ef600f5e9dc017706c157f9a6bbee4d22f563cb5c6017b2844ac80e1a7b294c593c898e620d12ddc212b9914aac8eb3d2ac5ffc465ce53184c26700333bbe710ffbc2e8a}
\pessHexLine{94f68e7924626edeefe1fbd5fbffa0657b70336c3cd489e42a29d2188432bb549ac7f0287402fc89451a72665dc5dd7592712da2da8266adb5a0dedfb98e0fd169587df3f5c1ea9bf730b0417006e8841792678d92302d1e312a1d5583843e1ec2392e81b300f09f578abe34faf0a731c62ab880f9332eb04e0c222ed24bf110a63c148b05fdc92a0cdcfc191026428b078480dba965e5709c9580b272916e32}
\pessHexLine{1897f6cd9d38259349df78f3618b91097be090d0d77e348c58728332f3e71061a6258324af97bc43bd3d9d17b891d10b45c6970c45e523dc26eff6e186e9317a1dbee3b2b803a621c197792a72935a0b89092c2b86b8d41c5110a1bf5032a5b8c25d3808075cfe1471a59a8df7f14d9456b1c8972417c8a2cacd9788295a058f8940a00badfc527e5fb1d42aa5cca0ac01d5064cf0d02db181beda840c838b41}
\pessHexLine{42ef1c3acebbd8b81aaec7890074f5ebc144427235262ea328fe3937aea54c2ef9c8d305f705cf1fb87cc6d8608c622a70c5b4500be1821cf35cf14055738ca2163947e2991b5602a4844c28fe318a61ad563e2b68380613de9e9f9e4cdea29d6595324327734a4327ae4677e8d479d698ee46af0bb0b3ffcc928891235e21595232c527a727f88496db62a547b3edc569411cf3f465e85bb16bb3719750691d}
\pessHexLine{15a79739a2071ee7a9a6ec85c5820a3594629920e49d0fc9a45e73dc5963328e7f161a0d27d36ab9a840caebe7de955a838e5afc15ca5a53d19117a3e02af4dad6e49179d29425b83aae19db24d16109c1a1be142568ae34212a2f349e17598106308f97b8815a070cfe7548651ee2ca9054953cae4b6dfa4b8b0d5fd3da2b7c35dd507ae7a4b9537898aac2941bfd46686e220067149a92e016b84313126413}
\pessHexLine{a9b91c3964234fc6c29440c99e152c0a690a65219ed0393cf0f10c472ee2e9a24b3af422647355c83905c19fa8ff6afc27ceb8a1af33170e837db73b3e9a61184ebc94ad007bea9ad644616b822e1c90de4e01c802d3868f9c5468045bc8a7f7872d01a9315d79ce97d0c8cc8e6b0b67be325095930b6b3945d67267ebf19a7116ce6df4612b923ec30043132331222baefef657dcce70defaf9f1c6c779e47b}
\pessHexLine{22c4a32a2a19d14160689f28d4a724a30690c9d197b691b1a01e079f6aea46622ec503666281406d335d8326c4b57fe83428f1ae8b72fb3c9455ae4586dc479cd8a3be9713ecf03e3dac05a6db93de27ca56e335b8f69bedd92d2c65d2aba3d30e69cee0b7ad9c0ca68498a1133c3c42d1410f4ec31e9e0c987a702677a974f0b733bd16cf48bc457e588316369e33a7b88cce36bf603a33a67bcf8cf91df736}
\pessHexLine{c0c8aebc6f45d11702c1cac194a2dcddea7ebd2eee0f1bcbf1703e830171eb5ac08606df17cece2ed7929765f1b88fcaeecc433c7d916b14de2c6add37bbaab26c15dc86fd7d50bd6be4562b7375650e5b070c560cf98301ad6379ed137fe8ab9a025bc82cccab0c6eafef9aac53b7a10d20f7b6e3e7b0f3b27d08397e8818dab90310d652138b1603c0ed3a3f35e651a9bc68d57654dba4adbefa87318af082}
\pessHexLine{3d6911d9d4ede0a7ee51da25ab2b642186c1cc39c6924ba65dcfbb6fd8a6a119db8f58ea303d78e17a578ea42279604f64c599c4a2c7caca28476f4f4f3efcf00a7fc8a3c1cdf060f676432fb68d972e79aa9943812395ad578bee711476a9ca2dbe741246ef4efe6aa8a9eee70649138fb3ad9730a7bee1314a73af3e9d0cad3d3efae8a3ff8bcfa8a63651da8dda50b96d5eb9dc2070d916c0eec839ea9cec}
\pessHexLine{96cd9a432db0b60aa24500eba54fa95b7b68a373d76a8e739fdccd9b5a2e53148696367c622f25976d7e31f4b23325a73b8ad1555c5cdf934cc5a1a14dcdd90d39b2f776857b5bacb8301ae89f5bfa13e2de2570d7507347eedb096096b1346dddc4a8f815507fc49fca544442a3a32d72a0b188b0773bc532a40843b981bb68bd49cc08056f77aad1a9ec2ca57d2de3c82746c7322de6d4cf988ed4f6ae1d8a}
\pessHexLine{f03be3aa3e51fcccee654b8bdaae744ab1fbb8dead1286a6638d6d0d5ec4777616c32008446ec67608833ffa504cec94eb31e192eaec2f4d64cd37ba7d980ff6060cb6ffa331c2258db168d34fee9b2ed3f57d6646110b55324d2306338770176345d91db522df8a27b58e814915368cf1a8e136739da2b9856aface660a588fbea29e53832e699b2958df711346b1f0f126d5398ceb20004f695ae2df5b6556}
\pessHexLine{c618655e8f6d707aa708331b60352e59fa0beef50497230f829f75cd770ae80a77b616133261d0bdfa61753b17fc21e1f685d5d7dfb976726a3e6f9896d1e30d37497cec18635a77635b6eda344333a94d0c361aece3bb0f3f00d107dcf6dcd877c2f6768e9e5ad9962a4a8ed7d4ddd8d8b54bf1be55d1d66f16d99bf1eadbef93d97e3dcedbef8d1fed90648205d892a90974d019f8d4b830f2cd28643ac483}
\pessHexLine{6ff5ed7f83f5d18003961f0eb4b075f52bcd06cc929f849cd5fb7fbb4ae88d8fe8fbf661463dcb3083033337f02be964fdf0bf4d89eb4d505bc96e3003e71fff7e7b66f127bf0b028e64fdc27f34fc08504b0304140000000800000021005456426815060000ff14000024000000757073747265616d2f504553532f53746162696c69747944697370617463682e6c65616ecd58cd6edb4610bef329e6562a95}
\pessHexLine{95260d7a08ecb44e1cb74111d788d25e829458914b716b924b2c57b685b640810681732b0ae49c1e02b47d82defb287a927efb434aa2224ba953a4366c88dc99d9996fbe999d55219349ce83a09a8c721193282aa9341ddf1f0e0743cd4622177a7a57b132ceee4e9231d741f0d9137e5ec99a3f25af53f3580b590641c90a5e572ce61dfd0381b73ace824056bc748bf79852d37b5279d92fb92a793ed46a12}
\pessHexLine{eb89ea1a38941325b8eabc3d563215f07d6eb45dfa4a255c8972dc79fd882713eb6b7d6984a74c0936ca397d5fd06d9a3d7bf96310243ca553510bf33a4c8861e1509454d0ecf9af46a4e724e9f61e85fb144ae3004f0e08a2bdf671df3ef6065a1e31eca3330e008ac66e14b35aaf311e6689d9e0e2a7ac4f3769f6e2352c65bd80f01366ac5dfa8876a19d19f98ad735de8fe4f9b062a5d9983ea41b58c79b}
\pessHexLine{63594d726680a0048e3b334d746effd9b3d73ddaa30da198704753e867ec945366a3f70251cc9516a98899763611013cb57ef50637a0c3cf59ace941a91d1e914ca35296251f53389a922cf898f5564102f5de0746566d09a22b44ee7462a3b494fb8e30242d0a41204a4b5c681d2b5e316cb20683b30c1e40ef073ab11545e10984164aec1ec86fab0c810d0e98661bb86a6dc5c80050af1a53a66e0f5921f2}
\pessHexLine{e9d7a548a52a06c739f05bb60453073cd78e4c2f91c9eb3b3bf438e3b05654390736b52f779653e25b04c994907112a5e663543ccbc752099d1503ab3ab2751a180ba8d15a967d1f679f625626223190a7d6b33ee105c51cf58d3ea0334490c91c8ea1bbb03cb75e4c344f8254c9c2ee09364ee04a936451627d403bd76ded570ef7f740bd70e81134e837d9770cc406225d62e5351adaedbfc0a78e25136369}
\pessHexLine{5d1a34dc58d71d1b8115f29eb2dc146e5e731a785238b46dfedf244ee11cfac51683b8ba91f65c9735e4aa1f71964cd781dd00e2f0bd122b2da6b27258aeb1f2b994c986365821c1bfc38233bd475bc7ecf50c319cae7b0ec117d26cbc3eb4c758acfa168196f9fb367b604008c4f4b4e28398a9c4a779d5c4034370b88e7d004be3fa20e125d20bb4ad7102290da186c6334faeb7b6eea3323f6e9bdd2bd9f8}
\pessHexLine{17ba36826b6ef7c6d4ece2678bf1ece2621dca58ae1b987d7e60494bcdf2fbe7b129e175db9ff0e946ce2c85757560de250f662f7ea3417d222a57935b9563b73f1909535cf608695aca09eddd597b1e7dc372b1a9d44e1688b065e7730eb87e553544bfb3d8688c8161bb6698fea606badbdd703e9d58e391ba0ca6ffee887046da348499f9e8cbd63cba5313efb60aaa190857e07997adbe333eed2f8e4266}
\pessHexLine{c25b9d849ce0919fc4ba5158737e5a6ae72b33526d1eb1bc30663623bcc50c071dc55351a249befae352502ab01f76308ba814234a0b8f0d31c22f02cf8efaf46964fe66affe84e9bfff32c38f92b6356598496c329c937561261778b9a692b10ad30d2c75e4e42fad275f49613a2931c5a22ab2a600cdd8642342b62c3c831b1b29d05adb021413a0955767f464f6fc1797b0a7c4b40fb41b38ee08aeacb66d}
\pessHexLine{691b096bdbe7ae779ae8935be0ffca8cefee29512113c7a005e7e44833543968900d3fe853367c887f07e6cf7c7878808c1a1bf6448d98ed71510e8ae636f92d01a0484d91ce436d73efee499d4dda0d1c65e69e20262c69fc615bef40e8c7e9c80112a15b295cda5741b9697ed72525f1e3a34b099e5c421601fb16ad6d973ebe653facf69a6b2dd4efe4086dadd196a97e733e97e33a7c78498171eb7194eb}
\pessHexLine{85327bcbfa4223d248756d2fb9098f45c2dde1b05275bdada25aa6489bfd79afc186ceed8672474df2fade395464216ad3f41030eee03a32277f85633c5ad13100ade8796a379aad5a57d1d0b5bd06f2731e9b0b98bfd411c7350f37be7a5255b9c049cde8d48e03ae8915e67b2aa6daeb9e54c182a42b2a5b673b0e33aae38c9bafb6e80c7621d238bb7051d419dcc223fc0e46b88ebaa00774ff942b18d090}
\pessHexLine{2978091159a2ff2165dadf5eaddb72f41d6aa8b637c4660cf0b7c4b6c0fe67a3c06d5a3acf9b3b6d875a56d21fcf933235c7b997c48b1a90eb48a4b5c3d5b72dd7845a16befdc5727e527a8b6d676b8d2e8e582b1e9b163affd6a8df0e039671bc4cd67d23f90f504b03041400000008000000210042bceb8f5e150000a25c000023000000757073747265616d2f504553532f53746162696c697479466f7572}
\pessHexLine{6965722e6c65616eed3ccb8e1cc971f7fa8a147cd86ab2a7c9217410c81dc3bb6a2db0407bbd10092f20a2d15bdd9d3d55837a753db83d2b0a585086409d6c0b906fc2eae083f50586aefe007dc47c892322df59555ddd43d26bc1162471ba2a333232de11195959b16d531e0465bb4e930d4bb2b2a81af6f75113a7c97af6491ea5b77552cf9e977c9344e9676dbe699222af672faae4bac88b8c3755b2997d}
\pessHexLine{5ab4f9b67e47203f2db232e58731283fe7513afb32195933bde6eb2a9a7d9a5cff43c9aba829aa7af659920f0c7f1101469b20f8bb97fc5016355f3239aee6846a103cbaf851f0376c516ca226c9af59c4b6c975d230809d145bb6ab8a0c9ed55994a6ecb3a2ad125eb12ddfc1ec2078117396e40daf5e45296baa28af774595b138aa61cabe8df2266900ea2b9ede32583cc13f198c6d395b73180ab39b9aed}
\pessHexLine{92aa6e826f7955b028df7667e6fc3ab266deb475c3a21dac0ab3670c70a839e375936451c36bd6d63c287298d600723ce519cf9ba8ba659bb8a8b66c8da465b034ab939cd3ec5b160122383a424600b5d806512b76f830d8003b9baadd10067513ad93346970ce758ba067c1c5a320284a9eb37a03ff6c99cd9820c8a38cd765b4e1eccb9f3d7f3e7bae004852c28022df8078b4f022e548594dd1179aa0e182}
\pessHexLine{35ec29bbfba73f4cc43fece9152369815de0db07f0fe117b3281ff338fc5a320805dc07e32daf1aa019c597850d0c2f8f018fe7eccee7efbefec40bfcb041e1ce801c12a13583460f09f270a3c0c79c03258e3c042f5e002a7eb4935bd042cd7b730757dbbda443530273ef8b0114718f15fffc9aa6fd84b80b9e2fb55ca7780e4fa96a5491e5549134f9684003f80348b99599bc2b015ae835b880f1d20a081}
\pessHexLine{712f9438024ec69a8416a4f0a09faa1d39f3dd5f04ac067d8b1809dc4bb5f35599acea76bd0459448d8a3d166c391806000202b202ad606169b8817f5eb28f59a968fe187e18961aa2e10049dda82c6175b37851af8a9dfa276d001b411b41bd6df28a5695a00406deb6f4e01047038864b7bb7bf39d338ea406119dcc9ed08b5cbf7969c15e4ed0c25cb04f1a5231d27546ba0efa15292b13352ce511bcf97a}
\pessHexLine{f1f0c9fceb298ded5a9600b41ccc103f6c38dfd63408006449d380de29e3c4abaaa8660cd452515d015a09a3b3c2e557c21280eecc99a23f113c8ce7726b7364c8027ffd04c47d4e52bb20262de0d9823d048550cfcb5ee6fd98de1ba5c1915ded5eb01001f5f256c86af958515bbcd04cd023166ac4626884a5e7468717b89a9c210d34d82633876c813fdc06a1f054522804862b8101cc413ce8fd807898b5}
\pessHexLine{d09e3c65362504f1684102c1c8e6841e3e13db0675def908026e00841e8094bb48e33f80b8d21e6140ac2d1cdb840d0ead49bb2650d1760b900d00b44f77bff91786cf61b9a57c3c46bc71f2e56d06d4fbb14db31ebbd14316311d8c203e93b610ff0122806b02df2bacb1e04fe8c8092c183e56b60b17b41cc4c4024e3e07a05b0ea8839030e264aad434be2779b07d4ed8231e137665eddb6c8c81b1e1e976}
\pessHexLine{85165a511fcc71a0d800f097687870ef967781ed93bd113421dc3591c172db9e172843cc26332bb8e75b56e4e124b0a82c411c21348c1086a80bb9c7fed2ce27f69ad67a6505b61598e4d9a10952d23137fd1474e8472443809a6802d136df15e9b66bd63412102991b97cd063e6c0f9b3ab017b24992580c451bac39d8c40e8cc26ac0183a90081fa223d9bd177f26cbd9eb904120affe64805f210154ebab6}
\pessHexLine{cfb38c6f13083e4185455c6a7baf8f6acbe94d29e035917252ebe83600a4b38222d128f75cdb1197460b763cda99fe4cfaad0518d027429e84ff3ac157856692b001175d69531295f246f047cf19f6705b143bf6b25c3eebbab2282de3c8b8b33e9731e8d2686e9c0c7b1a3b303dc3bd697c4f72762219e98940d5de149e7a06820773f32e06d13387b68608e842b309b733b4b71f85873d21824ba37e74de4d}
\pessHexLine{ddffdf4c0f99e90d58956bee258dbdf47593c88121a828abae7d9d1aa263845326cb6040758e1bdcc05221933ded20c25f15afc0de0109af9b5591a34284972a0441323feac89db2f78d6def6d46c8fc456472226553af61122e3ae94bd3371cad23df7e925fa3806dd90de1f1fb89955eab641dd020428637eacd05ce907f3f6497c8eb83d9a982bdda401c5a436827073bc043caa6ad74fbeeb77f648f95ed}
\pessHexLine{0eefdefe2ba074f7f62dfb2cc96bdecc2a9280ade4d10605d5dd036ee10066fc4a864b9614685c1f6052fca82fc9f7d26a9401d41bc01e7701c0890298525f58f02ee4de278ec509352d859d3e38b47bc8fa2068b47b3625ad848c559c01cf94ed40feaf943c0bedf1ed914045d8a0439fe51151b84d2db569692b6d3af6014831097ecabadbb3e10ced1f2c4d37f8116a89984d0578c3ff950849c8bae55c6f}
\pessHexLine{59ea2bdf2b8581c05ce8a450919738019421eb297068c145f67f18c125811c105c4581e3e28810fe4f88e30793264b8e90b0468ef02f8dacb4bcf81c84095fcdc0ffc79359c5eb227dc5556679ccbacea918dd2745f8cf1b615b85c43c4579413191e5f6193f94b0f70efd6758531260dee05ed5f0cf55a94a2f2e4be13bd8465161b04e3bc2309f55b0774a68d9be2d9a0493da6f6298f34a84ff81e5d928ca}
\pessHexLine{2f72da3f7b11c32ff0cfaf784d30a8960c613b06fc5551348facf47acd818d8917f93b8441ba9223d5489caf6f2ea5b7c4faf044d32f39e114220df51b514aa4a84f54489db50ca32a2c98640ee320a6c28548673f5f557c2ab5490d91af2bbed4093d707f86eadde660b69030f0b7301de1aecd4140aefe76d4f56ded4273c70b237154a5797c574936b2ab241bd85592dd635747ec62ffae948996bb0ae489}
\pessHexLine{10fbb438982c3e7805411869e52ffff26760f88bdb923ff815a1d5c09fec2f7f5eb29773be49b638e8677b7c1004a8c1ebe2f08f746013e299ce5378c1ee7ef33b5b36df7ec79229292d0c492642a57f8fe2840a0daf224639ce015ea2d26ab8cfcb28ef03ebcf47b0caa201ac63760636dd8b68d36b6efe19a1774c1444ec6188386b85514730600a9a0e9920bdeefacd0819a73c67079b786be876494138ae}
\pessHexLine{2adc663f49ad0d18ef6a21afa3d7646208ddbf0d131886a1662e2279b0825ac51d813c3da5840181283b21fd9e8621e7481ff345d4cc36e05f84f2b8bfb0ac0aba335591012a83ff1b8216a156fe18acbb5acf10d636a99b2a599b2cc57abf29f2eb8a553b2c0e82b05705508412720749823cf00b5620962574f0d4e7ede171d9d6319e8ea1b1244f4b3e084f56b517c274ae05cde5fb364ac5b1872921e131}
\pessHexLine{caa68117802408b63824ad7b5d06c8b8b42067085747826c8d41288d160b14ad3e29744ca01c8b4214de4f8e267daedb172e1b4b4751bdacfb4ab11c7f0a230bf411aa82f63541fb1aca31f85a8419f08b9e4a359b4cec196493bb5bf64311a17437c30ad7b7cf8993e39f26b7d269a9b307db1f9156798aa195c5f34a34b6c750218b62c2c591654060dcee29fe53fd6bc0aa0f390b22ab274028b58ee88c9a}
\pessHexLine{9c0efdc4ae7ca5978754c8236326a58ea08b91b17291f1ebc8644a680afc6c493d93752571d61da1280078ede23ecfb7fc7096eba41ff6dea9ac201cd6f7ffe1d2698ab89a0ca9c3051af44cece6eefb3f69ac7e5ab422c6ec60550d6160bc3216412c459aed92148be5a434075419bd6dc1cb2b564d266049abad587f838bcfa9f58485b9c9c8a4cf4f762ca7ac05642b0786f0b4e6f00478a3d15793472287}
\pessHexLine{6aeaaea5378ef32aaba3c21ab5caa951c346ebbb7f933fdf505a05bf31b2b621e77e042dba2472f68d2877bf1627e5401a5139b5e62ee975dd6e36b8ebde01bd6846ebdac1f275985ba9dfeb1f08434561321e67cb97b0bd2e9714e1c77d53b2eb113c2144b2b4086048984c7141ec45adb89479a370c3152f21bfc5ae238aa669c335cb22cce7b03b0972bd825d57455b42e2772bbd36da5150c9a668c0c33b}
\pessHexLine{ce5b93c6b8fc3efaec062d8018f3c6090041c207e8f580ed40c44f20db8e2058649b38d4a1d285c3563f685b063ac131ae2bcbcef36954f5ee9e8a953188e92a8124bcc1443afc4a27c55a8ebe92d23314de481f2d86b14a7869e997414942f1c4042c5f8d85bba7077e7dcd764c950d544b9e10b65d92270df7642e1032f78c258da83d342caa818c30173bf3725654d106365754d8d947cd6d6d05c0e2dbb2}
\pessHexLine{0052622be250f8289051478df70f22c11876e3c80b3fa5eac8b264009a52d314121acb6e458bf6a1e3a872e06874431518aac04ec8450929ecb2fbdcf85487106b78db1342b313d4d23af371b44b5b86695fa86fc23326354820d25a888cd0dba0e762e149b68aaf471458a970c5e24a6f66407597f6c1e14efcb215c7dd1270b892ae1710150ef7d2c2578231f9083aed15f058d9a2783d05c28ca58a9b28dd}
\pessHexLine{2829566c3bcab70b32aaaed43245528c134627e35cd807e12b8254b6a2033806ff1ae13916b6f88a71029f3a9c32490492a4c8b94816082dfa2bcef579c2b4131e2d35be4754d6f8561d2574ab3658f3fc5266c5a3559b3f38551ba7b269a55c03258f47817712f66ef51da59727e22f3b38e8345a59d5e3b8f4d7766d4313da8b8b879e64f4a4d0d61cdbc18f14a3414425f6ab89d57ae3e5959488c3d0c9ac}
\pessHexLine{becdb223b1d4c54688b3101c1055904d590fd1e5f80b592c094cb814350ccbf2b75884c70cac4da30a9c28dfb73cdfdc3aaecedae6bbbbba7b334f4e8424a9b1ebf6611f875f77b979d1d741de31edcd6b42f9b8f33429e2601020dc0b6ba4053d22e8023ba4c7b47bf0d02f3c4403eff04b74a484fe8eec7c5028b4f25d76d1d2f7d9f2e8bd31dd3ec6bd3cf39bc8342276d3776fa164edb918144fc97ce172}
\pessHexLine{f698884dfb9bac86fac66bf03b7cab5ac65b73bad3ca2693967e6037573bdc42de0ef77d784dc7764756daa8feb716fe5b064e8f667b526f5f3bd09dc7f7cb339ad89d962eaf83b7317d59635dc7bd9415fd3d1e7135190ca5516f6c5acb0670456db7f5f6647a7f2852caae25d3bf8404e52711949f4150e1028f1d0bd9fe900e566181ba5e61bfe34ade031833b34fbc338f3832ef90495446b3ef53649195}
\pessHexLine{bd0a8f4f47419eb5502dfc092dae5365cb447f6cb55c493b9438fdcf1f0bb0c413f273abacd88a7a468c674fba392d118d6dd6cadbc1895b6b6246836847899d3e8a3eafc46d993a8f1baedbd307d7f50fcd0f992b1e779d831d6a7fb40a36b296ab63909c9af6ae1bd9876699d6521663c37e3eca8d0ec8af748630b0949c9a9c121ddaf4974a1a351f4c278c459313eec31461e67cf73e7c9145c6946e1ce9}
\pessHexLine{a41f74002376df5f7c973d991f9a616e33d7559f87288f5009c8ebde9250626f4126533f0c62d005a848e658e272ccd70cc536ea26444ee71ee69e98dc2e51c2f4b92223ce956a6a508fb00513d97044b26f84059692a944151b199052374afc46042f0cf50c97b67d3d62e5cf3d433e387bc04a97a7cbb7ec83d2072119179d1db0334f3a543fa9e6b1f9a9c4e0e43dcb1a4eb723dbebc1f62a2b8e8458ed5e}
\pessHexLine{2598096228dd60d2654b48abae39fa2391bb39d788d384d7746600f6fbeb27f3afe5ed5ab6a128b9e10c8f9d6674a118e8042f5b3c66f06e0c629f94d51e2541b8955099fe4d031c5cac9b08e84cc39ceb81a2866acdee2dda3ba921a87092b59994ddd5262d6afe9e6cb32bf38e3536264200526ae05ded709238e79a879bdef9c7a3e288502492c3527f319c3bbd86c5a9b179b4063b3737979db1f2f5c2bc}
\pessHexLine{1e58cb5c20d1037d84b50acdd57592b97b9d64be7cd6d15e7309657e4917619048f3eeb585b9d54465a687755c7c2327b93450a7c106abc5fc23f7f28d87dc942d7af05b58b764cef1d4d60e4cf4e35fc2f01753d1a5f4b8973d150e552ba7ce08758c8c9129bc7ba60fc025c25ff8061c47aa13707557c2827023214c48572ca3585eaacbb59dbb8b6544bdb08e8248ca5ad90a029fa2a3bf598ed34171d546}
\pessHexLine{bccbcf0c0c1e5d5a9dab1b1e3dd70f743ff5b10b0843a995bc7f602e0ea580d653737fcaa307deb3c7aa58f42316afa3ad45a3fda57fc7ab7b4f588f3d43ca6c70ead6a5920d7d672e14828b1d0e2e5632be9041d660046c8234ebb6993efcb1efe713eed6029d12dab1db6b3d6983811477af23f9939d8b49a17d99ce4ed4f5f5d3585dfeedcd48fc9b312be4a17da916fc984fb89ebadce531a4150907d3bf}
\pessHexLine{5ec20b224f04716d5a5313c6e0bd44bc96887699ac20ecc5ddca4764cfa3750d213a3589c333a517f2ead258c86773e3c21c5f9c7d81714ea130e244403ab70fdb125d5049baf4d0d6a511151c93c5f27c091cbf10777f692bdf87b495e7c858291c5c57b2be859d8f679a22b097eb8de61e5bb2e9e0a0cc7df06f65544be55b1445b0424b250c8382defda684f8a4849175100324e7d9027fda97228e8bac04}
\pessHexLine{f5ba04215fa8606dae933c5a1f9c7159518f9831a553db375007d829ad7c18b509affe3ee36213e376dafad4f705aa4c0ea29050777cdf2881b84fc441b76d7d7843fd857687a16c2c543456a7ab09354caae6ee9d1346798dea5a6bc48098c6e01e48caf0ec77329041ca6f1834b26a4ea55e49a0183f867556d28ed5f70f55873aaff4e49d66bcf7b213ecf487a9398576b424af11abc2a15d3182a93d458a}
\pessHexLine{7e621999f4503ba2052a72d7e17a22f4e178394c92e2482d0cfb3bff5aab5f74311c774d77bda9ccf10b2a43c8fa8648f5c0306f3875558999bb364d2f4413ad550039564ae07be4bc28a80c36a8fecf94156449c14d64afcc69b3c986ae58e7fcd54af6df6f36bf30c94b272b5fd8dff422b2bb6ad231d6be52d86ecb68e64d7fecd79b85ba99e4bbe4a4f7ca42ffea8a02e074c2bd398ed84b92eee94776ea}
\pessHexLine{56f64a26478bc17b8c0d4f08a6f6ddcf228dc5ecfbf363f67d3766dfbfb70cf13d84ecfb7342f63d268376c04e78cfad3b50e642b00aa255483aceb58bd3b8261a591e3b8b088a61939a75f398c26dfb37f85cfcd224b61d097ad1085995584dec4f74a494f35d392648e77ae026b8d8be688fc7c8aba22f54ec2089c0b754fb8610ac61af597cdda80f8649e0c03d8f536ee86508beb0230619dfe9b8415759}
\pessHexLine{d266e28821270943c55b90350d8fd568ac831e80e302c24cec049e2cdc6316f19f231f8ab29718fce0ccc2571ca1349d8f7cd91f251938b2b086e1c146fcad905011051af1c1925d52557c9752425cd413976ff7c84b4fcd4cf570d0c3339217975b245714109cf7d1c113f925c2681929e9a7fadb91dd4071e157eba4223844bd7799a36b362d4330f4b1994bafad1575849e0bbf7aa66c28378a857c312b0d}
\pessHexLine{baee141eea3333c9f39cf32ddfd20d103c934aaf0ba4500653931a1bf9f3428dac79cae96b04b2873fa9556fbf13628a89607ca2ea48fef6f28b22e759d9dc5216788f1073e0004a4e39ff10eaeeedaf3122baf7599464d1f889943819c4a2070660f8bfeceefb3f59d7412501410656491681bfb26eae79b743759432b107a11b21daea9c422cd67b8e68059e16601080a49be76366087407ea525dc6e3b810}
\pessHexLine{b60fcdf2c1044132f0943ce17f0d0bbaf9979f079cc612620787c8cafd80023ee9fff6f37f03504b030414000000080000002100ed8d9ff4171000008344000024000000757073747265616d2f504553532f53746162696c6974794f72646572696e672e6c65616eed5c4b8f1cb711bef7af60908366a4d9b15672e060a5b5236b2540801d0fac4401220c5a9c6ece3447fd723ff6a16c801c0cc3c9290890b3}
\pessHexLine{81c040925fe0bb7f8a7e49aa48361ffd9a999562e4101da4e966912c168b555f15ab9564611d33cfcbeb55cc03c2933c2b2ab278f2fcf9fc7945573ce6d5d5a2c8d61c887a683ee7972cfc9286fcb2d5fa39ada298afe69f651b1ecc9f7c55f3f3f9539ece3fa5250f3cef572fd9659e956c4954b7920515cf52cffbe0e867decfc96f2246822c2daba286f7e78c940d33242b4256f074e37992089e794a2b20}
\pessHexLine{61310c9215a40c685a12980006e615e169c5360c5f67052be762ec82057551e2c079916d0a9a7875c94a92a5f115a9a0fd9c977c153372c1f826aaca1909684e6130cee0374d4392d555c9439834a7e99c3cab48cace610e1cc5abc404394cc6d28ae2b270161421304f78559290ad815552652488321003a16455d03488e6ded1079e97e52c45767316924ff9e68b9c151416567a5e4a13065306acb5455f68}
\pessHexLine{a188be6ee3d3ac2e3830d7bfab20f12372c62a56243ce565059b813f923a39121213e29c017f8cbe861908ca00644ad6f41c5693ad85bc182d6298c233db31274f402057b041494e0b5e8210380a18a4a7b706845dd639fc8675aa5d9a13100088a7e1e1591ab24b72422629fcf5f6ebbf4fc9db6ffe4626a04af8ea0e39962fde7efdbdfc613578845c93bb33e293d38fc95df1241a66640d6fe019ffc4ac22}
\pessHexLine{5b7272eace0763ac6b60187bae099f07b4ac9ed7413055bdf81a5e2313f3185a9a09a7e421bcde6a6a944c4ada5484c5b0e186ca437d0139270e0b3e288b59f3640dbf7ad73ce16ecb949c081e81bdd68ad6d0ebcfdfe37270b9ab2b20e369588b6307cd17bc8a848cdeb022c37547144e4784c38318c85dec844b6197b092151cc3846de8f4016ce00ad6c61fc0a65250e998f9c53a1603952802106264a41d}
\pessHexLine{96601ee4297b69b3b754ed25e842e5f37529d821917afde30f709ed63c655a988f291ed74f7cb94faf91df4ffc29e1aa83e8d262a8fbbe2ad04e4ce057b6f6e38a4428ce6868ebc9ebe9fb6107264bb3cadf547a7d56fbd8fc9e3818d2cc3d3676ef0f4a4dfe48262118923e450115725f9f9cc2d4832a7f3d819138b90da3f146054fa4be1d91c964955d3e07b347e46ce2350e7a3d35aa2c9964a10fa68b67}
\pessHexLine{a11fc468e5f6e254c864128548faed9f089f917b42718123d89f889af777e1bc01874d8fcfcea0e997c035f077260d2cce827d6d8ee5fa451fb1ce4947a04035158b1f686a49446de2b05c040bf760c489cb99a2694ee3eaca0f841e456fa0c9253d15060cb4245b551484f6f6bb7f6d6724dabefdeedfd89f5d82e12e7da1424ae4a21b48110416bd112cca030d9bde3677686bd26615efac04642b860a229a}
\pessHexLine{6ed84f2a629fd04a2c5090a3a9a1e46584727ab304cf8cce4bb5ee12640afeac2b4763f608289b25d3edef8119b1d2ad58d4f6007921e7da0cec5612fc23b739c163857ec5d8afadbdcf3fc92eb76c29cc0ac29090e211010126b5024017111a00e1072dc8068800d143632d48c83700d8105f097a0f3054c042dc38d3a924eb2c8eb30bd1b38161d6541a41d01ca050b8b098b0eccfb6ed362739bc913815bb}
\pessHexLine{4888916a7fda6e31ee162de904bc011a694175cb420630c05cb999891c22cb9195c759ba2948ae1bddfedbe9bcbc4a9229e26454e32569ec6a674dbe98e61d16d695d296e4ce0ac0f86cb5fe0907feb2d369b90fab1a178db02b6df910cb1aeda4e3ec1bb789cccf11893c5a65702c60643eddb5180088f6760811fb40155fe9252ca58e3f11ea2f8304545f76ced508ec9cc635c5973ad400d0039c2718311d}
\pessHexLine{151832c95046ebabee0d6b3412d2703735be7ce81d9c4f0d7afb706f384357a2c1989e4f9903255aec163ac8a3db4e9df63bda3e87aee61c91e39651b9ad6dddf584bac4c6ec80d55964791defc79dec776dc0875e18e0ac34659b7edc91dad8e8ae84185a22826c1f942c5548775c0e21df3a05ab6569886dca090dc3865504a03e01ec3849ea58bf7c965673b07d8f5111d53b24a1abd23c5ae82bd7c2f321}
\pessHexLine{c8e622807664d0918083b7105709b4258f183eba3b126ad948fe61b09255730872439cb0d9b14878980887eadb9caae0f033f657590d067fd71e391c1e1b44287974770e1bfb5dd7a4b39046e98e6fb4dfb3065ace5c110dea8174ce394e66a0fe4d0f9e3e4bc69f47610f819c940a90f27e0f9d835e808ffed1efdc6c7407f408530f2614753e66f3242f74834e14650579f8e06389d19ca5c3591270088e14}
\pessHexLine{6015fc4704617872e0c51aa01335b2ec396c3d766dea0a17f3403805feeb8b3056289eddcbd5804ce88075529b4e835dc4bb937d8cec6987e11e35b786865751efc4a4479600b9f0d834c82b6c63859d7bebcc0fc498513091b23c606af4657b666acd4c77cf4cdf79e6e20242085cf24ccebf143106ee729b40b6c0868e5b7c415f0a8b81c4cd3c795d46025dd864b834392c2af0dbbffc4335a63120e1024d}
\pessHexLine{538f591d85bdbbc2ee43d163074388ed9e0ca0b2e9d422a36364a74318053a1acddb4a3c37ed69a4a6d14627db3e4822ace276d8145a131ac3d728136e94e3fead14d730049e0d20791c40190870a6320dd0b59b52c81d5c6bc96d7405fa1848ef2d7757386f4cd622fab7e9d51a05430af662063da71073dd2a098c50d358a5af4951c7ec44415e26c707415c601ed40ed784b5e4a517b312234078a82e78c0}
\pessHexLine{dc6050c2ea072483b7c5052f31a92e62f66614173e37f7023746cf5d2d6f83694951b0754c7cd1e6f7026b9d53eecb6d58341205ac7576cadda689a5ca9859bea7520b9854b65cae5ef6486f4d2e52cfad550c465156360f9d5abecba2d8606ddc6ae805dbeadc631f942d70d2772ef294739475a25557f717790d74d432b931008f87167583250d9d536b152318ba7b0ac33eeb6e31dc00e85dbbd14da85af0}
\pessHexLine{f966f67d70af0c1cbc39fe96f60f1f876285fd787140b17ce7356941699fdb7a3d1b500d9d3d94e6ef99ba50142e38617863b606e889c60bf062ce584cf1ee1093b9f2b63164315fe11d1ee60062bcf0f35e1d7f74f60a916b10c3d8208a845641c4643e2ca1695d0605cfc1faa519591754c423b0d502ead2b402bb5bc06c8c852c1416b0d1148b01d02340b04a62b80b0bf2829c29895b4aa1d2eb4d725d2a}
\pessHexLine{0785473f5ae8e70536bf10d4b75584f542909ce9e8f9ac1914b3a7186b848214fce90bdcf9d01c46372baefb2514bc81eab718ef77d62828922c84fad8a4d738ed42921e7f8473b4b42b8d337c33d1d104115c4fe7c78624e2fd24f7344977105c823d48770c4961c6a028406a842119b5205e43f802095f08c20f470943be5edbe217e294b2b8ef886220a46a8753dd19d6543476e738153f1ae99b791040bc}
\pessHexLine{fde6af22002bebd54c4c090ff2878ec54486bd996dba6c90879c4e02615c9c91ddaad4da674d6aa745346d10d162c3307eead592fba3225da0ec1782f0172d119a5b9b05d544d2cbfff803b14612cf4a6f2ab1e70f815ace684759b8e4462a28129017fec0edc19e53470eed7cbf95332aa3eca2c96b8903626e2fec363c3cd4b475220c62d6a0b19fc27ca15334604a2a342429c17a966baeac1aba35803dcc}
\pessHexLine{33b51c0c7a26a258e01998b420ca000496584481664f154980a205591c73b492470158337c45035058dbee3573fa66f083dde2ae7bc6719fa8571d0ae2964beab41a4f290cd4f8adcf584a4a8da2eedbee1a9bd73b64136ecab4208869285165f4ba4c681ccb50c4be4405a1742e5bcd05b9544a74dbae23efc32fa6a39bcb02a5b4d213fc81565f5b98533795a19c482bb3026e7e437367a2ddf6b99b00d1eb}
\pessHexLine{daffaab9e780ef1720686bbe1526eea10877e5609650b60f5a439b6d431860edda5ec1855d8f20a78753dde42a470670a1961d98f2e9d4da5b275349c7285da37daa4c8e8f8bc253ae1a421111a18cf0c0022362d59d6194496c5cc56022c0e194dc3c2de01e2f9da6942774ff94892bb8770d14f70d16bb41e2746417e9ff3ee7b236c01a0f3d2caf98cfbe52c95f549ad9580a6d69f5765cba735624ee3d1d}
\pessHexLine{287eb1ea3154f180a316efa37c60bc84006103b2d8391efb9a4c7d2a334c448f84677b64225c2d32c5587078421620791379dc93773f6d5bd135168bd61af4d5573b9dd5cb41258b28c4dfcce503adefde5c0c5c046c3b84c337005dda80e62af3bf1d4af76f3ba174cb337453cf32b30c9bdf47b3ecd3179da5d65d3b246200e077394c22d7247505381d0e59f59a2c43eceedf6e936c121163966360ecee21}
\pessHexLine{42c568d5df4472bc9e86aec6f7102d7afb4a88de18441b588c2d43c3f8d6b403f7c740aeaaa4f0061af079321377d16815ad47d8c32cd039101104775675f8380268fddf3dfe4fbbc70233f007fa47ebfec3cc25cb67967d76a2cfb55a25d1972c5cc43460bdd543e150b56bb7504814bf7f49d3d7bf83602abb989b919dfb497d833242af8a7c9d1bced7d63da329b0567780c363792637d2fa9e629e638df1}
\pessHexLine{a58f196188fd6664378d4898ace35ee9b5cbc40625b787b4dc6b57afdf14ef90512bc07d7f82d24268921576fd95a9ca12188697fa8aca4dbbde2a75519767176c59751f05c56b2979794565153cafeaaa49735c62062261b4ac0b3751614e119c2f9aa0cbaf43b6bb44a9a7cce5b4232f339e9d249f34b59ddf6b3b3519dbe0e90d4b6106b919ac86e95c9e5a17e783a3597d5111f1f2a74ef9b9559bd73144}
\pessHexLine{edb1d4d73c57b33e03336b9f1bb70ae1bd96eec8bb9f00ab411f151bd9e90d12bfd1d7d60796d5bdffc2ba29b1527f4d128fa475021e27a031013fce0a31a0fa18c83947261f17b324a15e735382571f050ee46611b52383b6ba48e1a402b878d5bc7dd59ff3d3aab15f2dd98d337fc3c76d3413d829ba9e741382079ccfd1b90e4c2c3636b5df2a2df5ed644f7a55c7b37dd7943a7e7cb7b2beebc1c0b7abcd}
\pessHexLine{a15d9376f352cefe7a3e0bfd0c1a33ccea85b770aed1736551d37e6adaa576cb066116e8ba57d19f891cffeb35630f6e502c26e5b57755166cc3adc36ac2e8a113d0d604329e77d2baa7bdf580f27316fbed1dd3eb569791e6e8a9eab2e6273580581ebd832a0a3b4506a76d99df6e938cf2d566e6907a458e3b3f707e878faf0694ad0f7ea404c706689aa796eb3cd87962873ddda7356157823d257edd22bf}
\pessHexLine{be28487cc56b3572bd07e06b034de6cb4bcf9bc8e7da914ff315dc2122ba9190f4d5accc0c60957b6b3596cd16abb973f8e65d1fccd7756bf3cc056cdffd746f22c50e614d417fcc70a568b45b9fa0fae4b4eb9e44c882656cc0e693cb00ebe2767fb500ffc8ef8fda47492ef7799d8b6ff1f1960cdc43114a18f7db3464128395152038f3817cce372c4ba32c165fc527bc047328c86882b57c104761e4a4bf}
\pessHexLine{bf8f68e97c2baff3ad01c2c13560434077afa44f7f0440eafe874f07f09b99d8b7fbbe7718a77ae44cd49974ef335b626c50c8714b3bdfe9daf7db7f8e94b61e3ede43ad56f73f54684fa94f0fda937619619993bdd7606d378a1d65c63b3ca9df81af0a93ee5f99855966e0dd94ed888bbec3ddce43f989bb95366f1562e0c8dde9100f63bf5180dc10cbba91068ffb78247d904a5a29724df8a5b84190c757}
\pessHexLine{928130739b6b43fb542db7bbeda723e576935e03d1fdf042da33347bd9fad7b4c2ea1d60cf73aa84d407b54a6cf8753c3aaea7d22ccad71e4bc3a1ffb2e23f504b03041400000008000000210040e793fd450800001c1a000023000000757073747265616d2f504553532f53746162696c6974795065656c696e672e6c65616ead58cd6ee4c611becf53541004e1ec5263ed1ee5951347d8050224d901643b80}
\pessHexLine{d7036e0fd9145be05fd84d89147cf0c158ac7d720e393b087c889f20773fca3c89abba9bcd9fe18ca460018d86c3aeffaaafbabab322aa53be5894f536152188ac2c2a05eb979797ab8ba2e2af5826d276b2fa57a692546c579fb1508970f51791b34aa8e438d5ba9042891ba1dac5e28f6f785316926fc0b2488e3445be587c74f29bc56fe165833c20eb520b626158d4b912f915c445050c4ace53b64d3944}
\pessHexLine{e24aa8c5e215bdcda1a8951411777c61912b26721e81c8e1ed9b53ff395bbef58145d785c8491a3302e0968cbfe5e22a5112de9efacc5fad56be179d3c5bb2b710569c292ea1b8e155ca4a7cc8d316b65cdd729e933416f25c81aa582e53a25c2dfecea1ac901e54d29b83b66775ca7cfd926b0f231e73fa1271cc2b9e871cadcb23225844fc46308a098409abaef80a3e4dd34e96248f904aa274852a333440}
\pessHexLine{02ab38f92c5555870abd965ca12d271f2d16458996ca10bf22f893b87a5df28aa9a2928b45ce322e4bf4c0a4fc52b1ad4831476b0c3186c8b24ecb01ad8b7b87c1bb80337825725408bb6fffb5048fc135bed2cfc315383b5f005cac44c6ae902dae7368e0fc13fcf714199e005b1ad171914668ea9cdc4749fd9d96888142d3b3dee0e08e57c571e9bd73175826a7708edf67e7b06d5193c40287378e6233a7}
\pessHexLine{216455744f5c501280375674bd5c694e54671e3a9da65e8c2cbd12686f83220e447e4de8b92109d6f916120ac0df985ab1280a2aaa6c34090b2c85642e2232a0a20e5c311f8e8db13ad92222237af5fe1bd4b77bff1e2e7c7c7801cf751a71e5350afcd4c91bb9b9746e895c612604462511d7f89b952562cbba190949485541ca63b5cacaca313490e01f09a84226119b9623e399890b521309011b763ffeb7}
\pessHexLine{f621d19f66f7e3cff770b58eeb0639f4c772250c639cd4bf27eb6d006afced5610dde8b727b0989f2f290cb0fbee2753d7c442d94012f426a02f9d145cf1b62d1419bf6214da3ced7aa9cb519713ccb3e255f050d4e93c4d8a0bf3f4f3e49d778dd63e5bc2b9a68731a8f7c991522b7155a9a0e910a1db620f0b7f145eb2dddf0bf806795dc72a28bfbffc0f2a93634cc03473fe5e564c6230a13cc6466f538d}
\pessHexLine{ff89c712fe21d09c2ef7c3204ff4edf12637f594b9d774cc3aad745f1f6e6f27f019b6ffb8c6665ee7babd2398719d9a2e08895b4285508e30be16f30e93220fd35a22cb096fecd30ab0bbef81390aec3671b80b455d9d78093d9e2270a30743dbd0951489e673edc314de916d634f6d5579119c50ed3c3954555dd78b9064d2f98a2d6de214dbdc872a4e31aa1d9a7823a49201ff073a1c86d40bf3aeb777a0}
\pessHexLine{423f2284e1bfe174e9704aec0e553a093650132f867e4d1b24996d22b5b4f51f54b7f0e61058fdc9d6b001a620b19c0c3099388e0c409f1511b9a315d046c830012e63f4b8970fbdd9610445acd7188d07b415f014878406c3cf5c44b76d60fa5fd2302b8a1928989d0d5ffba65ba115185c34245544bc3154268a387e9dd916d718d126e2da1a4b5268f1a4fb45a77f4044011ba891f536c047923ca73e2d36}
\pessHexLine{9acbd9b819870bb741cc11865c641f60fbd27497d8abfe9c5fbfcef7860af076effe895abedaef8f67c4669bf06897d39b564b1b4cd2b4ae189b90c8bc416794340e9a0d6cb97ae608db2384ed90b0c98f4a7cde4bcc8f4a24429c3df32bee8aabd5df54bada034ae0a452a950bbf092c3e1d2873d92d6915038c2e5a617294b6c848188a57d6536632ad4a4d51f5382a6351a16fd3366a92c74d2cc0881ce0d}
\pessHexLine{7ecd6cf4d5a49b373e596b3b775f6866532b72bd679b02ec0a785e6ff348bdad4f2178a45ef3e8cadf8ccb1fb4f4fb09fcabb911e0bc23b818f49591cf97f596be189edb649b65c3b4590a33c04a4d67c2d3ade832b42b86d120a882c486efc8fc56b9f9ad4b69d2545d6c07ad4fe9de44fe4ffcd38434171c1b2d95d3d2253069dd8ce000969292b66f7e76d52195d6dd2ca9e1e22866aa4043a26d1c49df49}
\pessHexLine{8788467dbbf7df4d9d9ae837f14c5ae5de1c1d897b6fefd0d13bf2f6aeedbd3d6ced5d3b6bed3de898e063a641557a503361cff5ecd5e3c7f4a5ddbb1f28f13894d143db6c16bda55d8647e53832c396cf41cda6ac94190e4d79e9d9ee15a282b6f28ce3915d1a05e8299df8dde860ef117cc80b45d716752e4b1e8a58209cf23adbf20a0a3c020b7c90a301cfc25c9ffee85867057d28c87b3da4bbf1edbe71}
\pessHexLine{6d32aa75711ff6a37e50dab88d27a463d2f10ee354ccae8fd54eea69703ab629d33426d9d349a137cfda9f849bd9e3b6e9491476239fe63b3a704f4d5bcca68bce7c74d156cb63d70e5ec2ec307e24293470f5edc404145b25320e5af2eefb779df595dec1870de8ff6fa6dd003e08e8804d6bd210f1baf10d1b1cb635b69c4cbac3c0a6f6b2849c30207a39bc1bc3534fa5efb7b0bd8caeeec6978023a018d6}
\pessHexLine{a03477588188909d8e57f327a1357c31864b7f227a38763c3ab9ac11315f106adc7187d1e9babf55da7dfbd3124e5c4b2411de830e527bac9ee775daf6e41bb91743cefe80ef19e3263c4f0682d7ddcba75d69f642f7cbb1933f2ec89a7e1f3a90528162bea31e78862926a6434d6e0454abe44bea238f89dfd3e341c0f7c7fa9d253bef0fb53de328daf6a4a30142b8a799430d6f8a6263f9816052e01f65c8}
\pessHexLine{4394c74e796494cf45e07ce0d4493734b89dbbac65a2a575ad32fad2ecf29888ddf7ff196c00e8e06465ee0ec4786f715eb256eaeb7dda2b737e0be63e5e13d89bf0b9cdd0421d7b3ddbcef7d6f518dc830eeb25b476d1b7d57507e7af7b10e0e1f56bbd38c405bb0f0f1338846c5ada830d415736eb69d783dd71dcf6d7e6a61b00b97565cc6c79d81093b51bc63128f8c6ee81839b3678f1f127dd2982637f}
\pessHexLine{9bbffcff15504b030414000000080000002100a23b254d8a080000861d000023000000757073747265616d2f504553532f53746162696c69747950726f66696c652e6c65616ead59cd6edc4612bef3296ab1178e458ded1c132bd9c48a8100bb8e6139ce4110e81eb267d802ffc226c7334e02e4b030b4b96c12ec9e030439244fb0c8350f90879827495577b3d9e47068495ecb8351ff55d7ef5755adac889b}
\pessHexLine{947b5ed92c521181c8caa2aae1c9c76767f3b39a2d442aeaeda3a2a904af26f73ce13c15f96ab0e71fac4e52b1989fb29acd1f897cfeac29533eff88491179dedfcef9a62c24bf00734af2a81645ee79778fffe2fd159ef2b2e292e735a35988f912d781e531444551c5226735878a67c59aa59ef72c111232250eaee739ee9550271c5854372c0523c57159154b817b0cb9ba808829622886e0128aa587c765}
\pessHexLine{5d3551cd63904d49a2c8405d2c6264472c699fba1845c6f9adcbd04b512774af57572c97294ec5c786081425afb43022871743e5bd987bc7773d0f37e52023fc8ae123b1fa549d292ae97939cbb82c59c487cad72299a3a3c61b37979e7d5854fc11cb44baf5bc35ab045ba07abefce33778179e6d4b7ee76b3847dbd5f82bfcf1db059c9ff248c4b4e9e32f68c2f35095b0283667464a3f06866791c0eef50f}
\pessHexLine{b0fbe77f6738420a92d73482774f3c30e379938bf55c646cc5c14712cf59daa06980cd2cd52745d9a45a6948784856d383ddd5bf41047850781eea1e05cae8ecc3a2c9eb5036d9284fc80580bfbbfa1eaac0eea6cba19ac1c9e0ee98ae596cf14cc2d61c12f02bbabf7f0c4e144d0022ba21f6aebe21be5058e240cc02104aa84ff2986fd4990dde5491bfe4701f782a39dcb33701480c24386f2fb9f0f44c58}
\pessHexLine{bd84f38446f48bd1244a19464596b59bd4b14e00c504d9704eee1e96e2624453188d18046b1e8ae5724c657ea52da96c7556b25c897004f767ad3aefc183a14e76afff03d51c6314b571e5fa89a26f44551c1779baeda40d5a1fd10c17d24ea0b3d7bc0af322e759596f89db40dd6ed6339e85e458016014f310033770ee0ddc6dcaf5486536e68b0a47bfff0f2a545755c0eec75f3601249bdd8fbfaa2b2abe}
\pessHexLine{143937d31f84ed34df20cc109155f561b5a21b94c4c9669458d53fa6a7e90cdfd4edb2b58e018f907fe1d84747cc41a776a34b6b0bfc65939387be3f62a3d9ccc460cbf7c9213b1183ebbebd86daece9575f1e4c5846313cea816f300b524df0532dd3be3613b3536f4cd66a4907ed7a81ea5ac3ee5f3f83ebc05dbca17d232611dd8742cd51dc64adc1bdb562efeef6f616c4c29487b2bd60d33736fe470d2c}
\pessHexLine{b650647cc59002525b5b6a7b8657feef5a7f1ad0fa969ba9f08113303887f83312a3e3f843e8b27bfddd610f1c409062542d84c53214f925e573d47bd8fa5537d7a254276da4ecafb372a8f36cbd053fd720df4aa7769dead49d23f2bc0377c03732e57d3108c369cb7d2b8f366d0e0fde7bdf40a443ee82ca8e637896d8d2809525c77488695228d26d0981ca6ba81690daa218032f1e1f7d7e747f77f5c33b}
\pessHexLine{4f5fcc0193b883ac9aba366227d621ebd9030659957c072c3a4c50473040e59e212de560d2b1ba506d523d260f70720c8be33016189462d1cb47a3f61bc951cef9a097a3bbc4f598d573dac6a42ca28b030181f155f64a839b84834180a9fc8ec37db7c6c2c897b4e4226c57ddf8c37c8fff34174b45be57e0686999b28c4d4d6fc8d9d048f2c7e4b04e14e6dc4e1ba3aea3b5219b852e76dc9cb0fbf675ab22}
\pessHexLine{2c754d05d7ab0a1c64d568bc6ef1f8b630ab31d439a66ec66398e0105015b78ea6fb28fc9e06dc4ef55a9bae9971bf520949dc01c25a48414571861e7957d1cb84cc581d2584020a0eb058c7fb9d7ea3df67f450a1f35bc55cb862e561937de5ef392a2eff3c8363f07b0a37d3a4f7af9449fd3e9898f5be614f8db646510a4fd98d8f69e34400ba7b3f1fdbdb9a017721b02268b285c479325d3fcf2b785686}
\pessHexLine{f23cd311c243db5f3d6dfbbdae53c9748af8daf3d86251f135144d2d510815753a1633ed8e5d217bd95f311d0a64ed16dda450c924a864c26af812d12b8a3e5c1428a1983901481694257655ad0daf7b630bf8d6822744e1120d8b07efe0f8d28174bf150a77ccba11a351579c99e050404bd014763c8770e98d7ba061fde68cf7bcf2843843b6072d5b8fed7d46314ae2494e6d24df42c51af2c6fa3047088b}
\pessHexLine{c8aa15634a063c73395385f09129eeecc6293bf8d65f36437fb98d91ace8844f55fd1831f116e2bf6a678961dcb51da8c391e7906250968e8557b09d5945bdbab992b6c3aac4352fdd76d9d58684bf4f0fbcb358c4e8ca30425f5428ba5db174a0d86bef6f9f61ba9719c26c96a6f4295ee2704dbc487d9c213b6225fad0dda2dadb05bc93444f3051604bb9f98cf8367af42d83bd843da1551c9aaf419ce96e}
\pessHexLine{6daf8beaf546b7cdc51ac69d630ba1a43090eef6ca36a08203b95bad0bf9f7da6daaf72e68f91a927febe80c8ce6c7eea20bc2bd0e16c256172ec7532e0dd4bbaeaea5ff4e91ae055ea105e8b3b6b75dcb700d1e519f6b9d6becb92d9e519fe6c6f670f142333e6275140609c37654b50754da91556a55dc69ddc6dd8b04062e0a8be5e94f6a254f11302a14aaabe734069b362fe6114636963cb0c4e203bb61}
\pessHexLine{8e90b6ffc2dc83010d2c61a99f51f7faba9be073429997da57edb2c9735368bf29e93f50bda1ceffb6b6df2ff78eddf9c92242ef6f5f30fdb614b1fdb75ebf63d641579f87537d5b8d12305966ec61d09dadbf2c522a9d6f0873ba6dd1448715ad6ece758edb0c9f1c276807b8dbea74af71d9e8a7bce9d8d90c6367af71496b7a1949d5fb485a774fdeb6400ee96706c9732b4f49bc98b67adfdfaea937ed20}
\pessHexLine{1a06f5f284ed665d2337690bf45caded9b7713a7f7a6764edc6aca867e1a3658e054e26666afcc4582170a1f4e9190e9310ec47494b0aa7b637d9b88666668f887b70af24361897da21b685365b8ea0edb30ffbf80865bd11d82466512e533cf03d5fb61876dff60a1a3839e9c3010e80be323a73fe2ad7062599b37148515ed13d38a8748e56611606360d2fbd160fe44a74b016aecf8495ecf31473c64b236}
\pessHexLine{ece29ae77104a0918e95a6c7ff70f727504b03041400000008000000210011682e297b070000e01c000026000000757073747265616d2f504553532f53746162696c697479526564756374696f6e732e6c65616ecd59cd6edb4610bef329e652844a65a6768b1c1cbb6d52c740d19f18717a0a5c6245aec4ad492ecd3f4b280a044810b8b7b640cfe92140db27e8bd2f9077d093746697ff1245ab0e9a1ab025}
\pessHexLine{7267be9d9d999df9761d4837f3b96144d9c4170e882092710a270f4f4fadcf64cc8f5920fcc537a198ca38308c4f9ff27924137e06857cc29d54c8d03064c443481cfc70e181983d8a78cc5219278611b280271173b8463d4dd944f8225d3ce66ea69493425b4fcae2784133ebc7afc49cbb8f992be6faf90b1e87dc3f4d6354cd4a21fdf248064c840da86aa66399c582c79db727b19c0abf6bd5a3d8e5b108}
\pessHexLine{678691b358b0090a7c1fc03e2c5ffcfa8361dcd9d98123ee4897030b41922caed7153391428eae90314c98730e224c25a41e47111c0b990f8e4469fc9672ad66c1ce1dc3e553c84257aa49c174719e63114200cb97bfd08c2330237cf7f02213b975c2e3004c353e1ac1be01f87344333f907330a759081e1c7e0c2ee97828b1fcf1793deec2a587b6a2522a8f51740efb87b07cf547a536b772b4d28cac6411}
\pessHexLine{04a83f866a68b28004f3824196a06350328ad1c971ba68882f5ffd89d822cc3782b7715b401586cfa7a98d401a05e76651e42fe0349ba48b885b7c9ede2308fc04ef9e320c95d0cbdeb65a06c607f32ca823602759b03e0aacf3ee757f64545c4c34635370caf85d72329cbba7383103d3ac93c1856804f39172dc614bae466365a8b57fd5c211360ba7d2779b3af8d2f15838e3602eaf7e066f8caa1edc4633}
\pessHexLine{3b515789fe1a110fc146258fe51c308b1159af141d643b3288206a99b1110b7174fac81023f2b40042195bc548ff3d2b92cbe36aa80e4e2a53e63f9c3b3c496c596e13b6f54669c068cb070284df951ef4b8de2c7c5f394cad1ed5ae319b4b00bdb05e17b20cab0e063d72ed0e11b019b7e59422126429152d957b5392b9de1ab75b9d869fad85df6e511ae9cd4b82eae4bcf9e605bd15ee88429cf0d4ca4291}
\pessHexLine{6b85b6a825c2efa8fda05bb0eaa85652bfb285db90573bdbedb329227be24b785a4ca81d4bd39277932c2ea7e91a500f9d01c3ca82307cce1cfc5664319b4c629e978de2a827770b7f96c191450b0212f6461d90fbd70061ab20d5862a606c070baf980a873a52cf96f2a8142eaf9e61bdd8c376f21ab1bc22741eab863e80033505be8c28e1f76122e7a711f647427d1f76711cdf9cc828f3190509dc7257ee}
\pessHexLine{2ad4fb85b5e4205419558ff7f5e3f2ea77253d2477001f7e04b78b6d6b0eecf836527fee36a758b337752f686f51879e4bffdb919871197ad2e72d972b38f427fe25af1509b852edc65d2af619f225c57e28db9be2fcc2462feb87b33a111d43b18ca9523ef1312aef20d85415d7534acb29d7b339b845652bc3e2ad6e935a63939f47d66ed3215f8a69fadf3b4483a40c2b699f5b9ee0a0d908daca32ea2aea}
\pessHexLine{a5084360cbabab3e381c4e86f18a5dd983f1791865e92088b6049dd8e80c2afe14bb8c62d7aca1ad2016ebe999de57a1eae4c8c684282bc1752c46276623cdef8f33df87a43861e0705c9e53601acba0cdea91c00622c123001e8a04f5811d64fe7cc6634390b7c6c8881d3f73c928d2e373ee645863aaea80a7083c3ed081821ed4d1a1737030ea834362c1d7b2695933cf450249864c4a203ad25f827098ef}
\pessHexLine{17078db2f817d6d9da25481ce2983be93babff3e4f914962b51c8ad1c6cc50c98dddd861b1abcc0cd4ac65db40cafb0c06375b342ed305bda0ce0c0acedcb81922c2adbac04181007017fbd050bb1a6d6d20f91baebddbab05915606793f7a632da54e867efc0d7530178a373dbae77c31d095152eedfcca3b37846a5ad5a8e29db4a976b55ac9b05c5e8503ae4363cd6bcc5c1cdeaa75bf1dd8bca8d5a5b9cb}
\pessHexLine{abe7dbe583399898dfe27657648abee0c9aeb37bcb7cbf5dadac4db66e16df1552e5d2e9511d1e6b868585af22599b1b7ea593445c11b3211e6293a006a3d5de98952863addde273afb5207568a0f988fef1a908395d9ba837d6ee580f597bf4f5139b7ef50dc9df7f511d8f659de23978211dd42f9441729232ace48414f25b637a7f0b3569f1252262f669578e90b17aae66f326cc2d225e704b44efdc59b4}
\pessHexLine{fb79f38446daa312b0b8a1a893bdc0250adc3ab38ddb973367edf9715dda1df58aa986e1aaf077b6b2e43da55dfbb9922d1ddbbea8a85bd218db7b99fe76c4633c6cabefd5a5c54c73ca73750ff94e09b6be0a6d1d12de26c3ae87590fdf32abdb42edc5044d6ffa6cd097aae76b26f6a4499992f286b6264f9844bebcac094f2d1b20f5d9d1e1301a098d66274ab2e26d4ab26192226425f7da51240e887926}
\pessHexLine{6b69949ee17f41a3ce158d2a32b09742d124e7564077fe59422da4f174b08100ad49abe238d04ea9732bf158c4ab1a5e519cb78859dab97b77986435bae43398c3a224415bce3d465da2118b2e215a8333dce60a50c47cafe1fe0e3fba11f2a2855cdb4c899275efdcda351b73c8c26496398ea1c3e8bc5cebe65beaee75e92426dc355850b63d71ca5b37e06b2843be717f94ff88a81906e569c916d6c4a251}
\pessHexLine{c4f885adb3ba139a0d7b5187a9ddf4f3bacdb75a3df5c4e5cb9fb44967f7cade97530f1f94a864740ba71da07a3da6c60a5520be51f64cadbbb7aab00d3bf877dc604b0e901806c792ddfbafc57f00504b03041400000008000000210066e9aebb28080000491e000021000000757073747265616d2f504553532f5461626c65576f726450686173652e6c65616ed559cd6e23c711becf535410c01806436aa5}
\pessHexLine{e4b489ec686d2989602c14af6007bb1006cd9922d9d17066b6bb8722d708102041905c03043eda47fb09724fde444fe2aaee9e3f6a286a05c5497490c8e9eafaf9eaebaaead1b248ab0c83a0aca6994c402ecb4219b8387df56a7229a6197e51a8f4b795c84db5fcb8589695c121d197c2c8159e65627e29e6170ba149e32fdfe0ba2c345e81dfa03131b2c883e060fca3e0c77092984a64b0d84c954ca15498}
\pessHexLine{ca44188492b7477023cd02920c450e89330c224fa1cafdb720b85cd02345624b34a49e5767728de9d8b0e320736d54654d92e9b715e6093dd4806b4c687f0ae6462618054215156d4552840a8a1c21b7d1c085a832397e0d85025a72baebb577a80ab23377de4e807c0914ea2a336c82c5712d12e3964983a048a098d91599a75822fdca0ddc10bce35215732596802b9155c2142a209771856a03e474919259}
\pessHexLine{9953cca0ab1215612a39a809bc2c5ad8c60a4526df091bee62531664494b1d90f3ad0cce663291a473d3116187656e141121c174128c0f8220174bd4a520c0fa4cf0a92dc87df0ac385996999cb17eb65c5385f3f6b15449254d2398cf33f4cf9c8656ad07609b71e07865adfe4a70ce359ab828ada9a558ff1a8532531446c3d133fbb325f019269f604944fa29af052ba28be5c6973740ebf01c6efffc8f3f}
\pessHexLine{c09b97f89af2093757f0e5393dbcdc94f8137a7c46b0d04738bf0a821467505486b2a021d4981197292dcf816448d1bfbfb21f6e46fec921dcfee5ef5b6bf0fc1866550e311c7f08b58620a024140a97e0d8c3c1c753022d2c49558d8bf576749fdd00e82764fea0f6abb9f5e185349f63623d7332ad1d2821ac43aa358fc0e9184de8efc4a036a4009ec1b1dd4cdbcb09b3d44b35db2687a3c91ccda77afa49}
\pessHexLine{fbec887570d4d30ded76e761a68a2569d431d1358543e712a372cda86c690f07dcbb1e756ded90b0963d26cfea948cb8f08ce11273ed4fb47015888efcf86dc5a0bf26ce1825d7aef8b81358d8b2a0702eb54135013a1e79e18b90e51233634695ef338a225c91b55786cb58784699434add92d8703e1aed5a2080c8518660cd104c652ed4e6a42cb30d84efea23d48962e4f09ab2f00ac2f5e43082701ac19a}
\pessHexLine{a23e1ad1327f386c79e55d8b93422942e87e172d6475302b3876f5eb2c93a5b36a5db406fafc20da348926395c1b58d34795d06e0d1ecfdbafbf251875640d4440d5f3f6ebef484a5327a12450c06fbce908eac863c148d077eb71042f8ac29616825f66940ea651c4c8b03f3157e5a8f5f98a5d986577f29e49ca2425de2c14e29813cf760f9a72eedc65490250c85ce6f386007a070368f31cd3fb381072fe}
\pessHexLine{7ec647f67cd460bd4fae2e1a0c3c6db8db67278a4d5a46983e254cfde7c893c3d263c4eb47bce49ef1b1a8a9d2c4b0972c83b1b410bc0773e0830f08bf44a6e81c2301dafc6cf44846455c47cd1d5e35ae453b20ac231e5c5f0a753d44ab1a373f91c47ab3a451846ac67b16efba347b3da76f2b49693ce7f8a93e0c55e9d1846d1150bd2d83f5bc06d11e24b0821342939ed8a6ef50e5684a25579ce83aaa6b}
\pessHexLine{995c4f4572cdd050c73c19688c2757cef1c7f42ae126b35d55917bd7709572db53344c5052de5d752d8f6a84975a34566efffac75504fe6b9f9f5ed5caef41923e71fdbbef52b8e0a5339a40edf8f59bfcf73cd0d23088b4c61c6936763df00b647f1dd5a6c2fd692337d674088ec1ee5fd70dbec1eba4664d3d1c0f6bf10187f74be1728aa9d38b8403dbf5fdbeb712b69859af562dbb924c684d4360469f33}
\pessHexLine{3470ca2b0fe733ed5a08427221730ef1b4a677574d7bbcca767caaf7d9591ec2cd3621b8ed9e42780a1bc672d3f8ebaa83f0e581cd5e41a5b9d03bdbaeefb8dfb0e91793da9fa66478965db5a5ca42b210f99c7c92b326ed3e2ef2850e590ee36de01b8956d2251e33ea4a0f91e628633ed1372eaac843c3be4d37b1ab9e8b8d25e49f8890c885d9bafbaf7f423135d4edb8aad20ad5042aa30cd8c2016655ba}
\pessHexLine{52d83ae2118a61813b1ebb12c115c6da70e922023467825db8fddb3775727c625c323aa63bca69b7e6864120d02e56d6b3dd2e0f10d6c93ba734dd5c0cfce2e71f5a9b7e4ca0437eb3a021a39e0efdfdd427fdc06a3c686ea1bea2ec180adc34f1b851fe9183e4fd07bd9953ef15a30a10ec1c712e9e3ca6ed61e22143d1de483bf3d8fe58393a5d542ae9f7b9c120efb687bc2e34035d636bbadfbee04e2c6d}
\pessHexLine{d9332ef7ed44e19c8965d3621eed96ef42bb3bd7e0f3d0a3515a090e211c76bde362399a30d274e41da07ce2e8e6b4d7f37dacd90978b8e6158e80fbad77d3df202d9e344aeebfa0b6a0dbd31afbd743fae9279edd81ec4e8f4f1f5f6c9a82e962ab07e5c1a1c0159eb64ff67a472fb9abc15edf13e954d1d027b5a3d9e9e84f99fdd1b1235cd79ff8eeb5b463d1057de70cd012916bb4c3898f6258f586da2a}
\pessHexLine{9f1559ea8f926f8975eb9e0a2df555bfad0f133cf22f665ef00eeaa6f68a691decbed6a26dd7f67dd9845fe8fdae50f62a1a6738b3adc6bdfbd87ac3d3cb8e65ebf64dece2bf42c87ea97d7a6e76dbc8d330d4af428fa94dcd1d600b2d74ae9db5cf9dabe78309ddb69978e8fafc7052c7ffb3048eb688db7babf26931e7a99f9a31adca5c304ffd6beefefce4dfea571a6755461316bad7fa058f79019d067b}
\pessHexLine{9f17046c291469a178125446ce24d608901bb30cef1bb732e78ca3d6139e967dddb54ff2fa63f7d5cdfb15e4cef7de54d08dafe1d8ff739bea25ac7740b7de200db79dc117447448ba6aa3edb6de33431159a7db223d7087b9efd0ae83dd3cbcec14ba1f808dbdbafd60623ea21aefa16727ec1f9aa4ffe9d63590d86dd6fa5ef4548d680fc53b9e44c343c393d31df374f09f82df03504b0304140000000800}
\pessHexLine{000021008e402ce56f050000d81900002a000000757073747265616d2f504553532f5461626c65576f726450686173655265736f75726365732e6c65616ed559516edb4610fde729a67f922d2b1625b98e0003b50ca7ed8f91c6010ac4709515b91209905c86bbb4ac14fdeb4f0f50f402bd496f9293746697944889a42b5b816b03b6488a333befcddb995938146e1a70cb8ad369e03be087b14814bcbdbcbe}
\pessHexLine{eebe67d380ff2c12f7adc7246f7ce3a794452a0ddf7129d2c4e1d2b2bebbe1f7b190fc16323bc91de58bc8b25e1d7d0317228d144f248819288f037354ca02500b01de729af82e38c2e5c0efb99392950416b91031e5df71087dd70d38c41455178e5e5956c4422e63e6f0aac00b41899847b0fe3611f38485b081d3ba63894f8fe0d7054410c208befcfee76f7073c53ff044c0e2d6b224571311536410b2fb}
\pessHexLine{1f384bd4943325c11e1ed30fa13c824be678803043f0a5869901e0773c5288507340143070fcc4497d9511112cc1c1bfdc85e9d2fa588eafab717f1ca17d18a78a77404448a0eb265c4ab4f8d0c9bfd1dc442232b71a91cb67591097148384568cf0722234dc36b4240f3059e86b046f7c62e09fbff4c5a26db880d19905b099fc6ec9710c2d912a5c5742eeae0d876806d0bad22f6a34df338cf3f34586be75}
\pessHexLine{9c2dd96bb7bb9aa50b2155d761899bd9eebea855418162f33977af9e9b0813c09b80cddfb3b9496ea683fd813770d1ee1d67ee7e6116dc5683dcd9c4848b7b00518dfd3d67a5e0b6892a52c6f9b3448084552822f696d2c76a406696855544243c2c6de209ffb47b985a501bfa59bd7f06361c3c4ad7d043ec54b5009205dc142d3a50b7ef275aedf2168d44c8e76c0d73ad97c7832c69ae007180105b54187c}
\pessHexLine{6a26eda2367308129b1d96572cc737eb6f3b4db2c6302b6094b235c5baefee39615ffef81b06d8770852485968d3d5c25cfda2b3d98abb52f1589a6787305ca1f418f6248f6e1b333e8945b08c44e863a3aedc40db29cfd888023fc29eaabc6262372bf09378a928e84f63a7ffbaff15f8319e6272555ffbcd6e3074a04d1acd44e05620ac237625c5a7115ab5693491c8564e5671ab6fed017e8ff58e7076c3}
\pessHexLine{3498047c623e660a5de4fb6e525ca7bd46b1ae944f42512ab82514f64e6ab01f2ce80f267f43f9e7fb01b8d5ae9e047338f82f9adf0174ee47d528bed8dbaa05bf86b6aeaa345a5f7b2c418c5afc215778be08781832988904c7dfc849b8e27a0e260dd2d9618ab4e933c534f503178f1e5deb478cd55bc6023323b9d4663c896850f713087c9ccd115726d4241fd7b1fc47825c82489813d02238a4d1a49d27}
\pessHexLine{389bbeb78bc28e2936b3f2d84c14f8a647973d9dd631ddd2c12434593ec564ea670b7cb6c85e31f69e838f8a6daed442e8cd93e1b07f420e5015fd5c588fe8fde4abd7ef0d6c3b77b6a12647c44b7a446ecf578933b2c8fc6fd43e8cbffc72c65e37ff74e9ec43345669afd0bd9bbde84dd05995aacf78ca337778aad277b7c094897f05664abb8d127090116e92a077560e1be814e7e80b80897eab95e78ade}
\pessHexLine{359ba2501e0193ea2d560667f8ab7d41e247f3d5d236129bada4335da2bab875ab6a6f4b1bb6c11b9b8162d54172c3fe5a65b963f28344939f582cf0d9d89853d96f6e89b5fdbfae71bea43dd2348c0ded817d7a5ab311e8b6b64a141c11cd461228bec726a8221f5b43f6d62cf64233f2f018f815f3a2761aeb76ce65d31c587f6ada6322a9dce50383cedf89c9dfa86158ec1d0ff24ab7c1f3d69cbab6ac53}
\pessHexLine{e879e5e0f13cfa6c22a37924ebdbdf9e3409b069deca99dad7a8654cb03aeb8692cbd0ce658812c405665a872dec422e777c97b761bc32959f689f1686cafc84b0d908cb279f2e7acc049e7525e9e11ada8fa153bbc025b510da60d734ab67ecc233cc0b0e9b230dd70480c7464260bfde98b40fb3e04efa7639ba0a44b47e4544d96a9efcff4d01f5f37a45df672f620fb347efdea64a55d341643d87c54070}
\pessHexLine{023d5857468e75a0f17f1dff02504b030414000000080000002100a9690e4fdf0b00008b2a000023000000757073747265616d2f504553532f5461626c65576f726450726f6772616d2e6c65616eb55acd8edcc611bef3292ac8211c6b969694e4225982255b8605289623094e10614571c89e1942249bdbdddc99b593530203be26087cf42587e409728fdf444f92aaae26d91c726667579200edccf4ef57d5}
\pessHexLine{5f55571559caac294410d4cda2c853c8cb5a2a035f3f7afe3cfa8354d903959b75294c9e7e9598fc5c4c8dfb22df8aec77a294ea22083e7d29b6b5d4e214dc482d5293cb2a083e3ef945f04b78be4e94c860836b43ade44a25a5860d6e02662d409bc460ef92563c31c9a210a0444223f332b7fb072fd6b906b135a2d2b82c14223917da4e16db5c9bbc5a41d28186bcd2463516012231d054e93aa956228b82}
\pessHexLine{07d5a09756c5694281ac04c825e44643929a26298a0b58e4665124dab4d0652d5442f3f43c900a1248254e159561bc4b254b6a4c6ad3282b50951b01e7a80ba9227881685359d67981db899276aa58bd1ef44521d33708a11aeb4347f0b89b7322ce69df5436f837b7aa080adc4d25856b4461483f2b51116884e3ed92e62a6d10c05db0cb9f58f87645dc5a89c0ae8053b4a8139a8cba68aa0c61d38a655235}
\pessHexLine{3a55796d7ea5a1b40c805266a288e89c8455d54981ab15ed59e33a38093766c19c123216d6ef5c2981a75005381917cdabba31113c1869a7d1025e4f113562e5c44aa0ee857e7d3760f579f3983335923447c555e7b268680afcf1e9330f092aefb5c7f0d711337089b04137354e77f45b24e91b8132e5a82fb54c528178019586ab3445a2f0e0d24669da2013292a4905c8d6a2804a884c5bb6c94d05462595}
\pessHexLine{2e12a66465242e8dbbf9442d90bf4db2125170f27110544929748dbbb12dbe2021491f5fb3be8300998ad44ff1238387f9eaa925ae549a3b7edfa0984df9a0580501da472c6bbb47996c9f89f47351a35ddebe79f3e64edf9702c55a880431dffaed4dfa47e67d82f232d1e728ac4950ef19b32a826f92a2413dc9c6e83c136c5b051e05d331cb94d01a145926b10ebe154a4680f2b1d86843602583700377e0}
\pessHexLine{eddffe39830dd95b00a0f36f05b7e10fa4ada2f3b803df585383f0616ef02b6c667660106462c94b4596e9dfb9f5fe02a1c16fbc090e0e5b4c77a05fa1ff0e77eee16ef912d6d8e886464622f5e0133091c5849cc0e38c1ca4978351a7200a6420aa0d4749254a0f534c332eae840cb10084fbb11074c302b7b3efed8776e71e2c2eac66cb1a4d102dfe658f6e0eeb39bcfdfe1fe8d59a547cfed888533e7bb2}
\pessHexLine{f7ce4da33b5064b93a27d40913f78d103513bd05412e00ad8d1b359e179201cd04e96b0f9fce8af67c9868b481bd0ad9fa07f3f38fd307e6b5f3e185dbe8d61cb6d16d78f5ea55ab1d6c9bf567d2ed1d7bde611f8c3bf0055e2e2468f4b81f1df6f8cdacd32c1ab692b0c56f093a900b4063cd22bcd3b0e17fff05b52cf88b3d8097dd0a732741b4952a4eb496e969d0e9e8d159939f1f00174e6be8ed0f7fdd}
\pessHexLine{d7d51a9891281841f744b1329c4fb6176269485f831e5f813448e5abf565a306c710932f8cc92d5cd164ad697808bb6173b839432be87f0e0d64363483fe149cce3120e09d0ff021af20447a593d7ffff751b06403ac968e4bd4650239dcbb8feb3012772e915c922d6f2089ce9362368b56c23cd18bcf21a7df1d9a676285e10f5ecc1ea043963142d32dd0626e0de5ed4fff46bb60ef4016732bcaf513f3f6}
\pessHexLine{a7ffcc2d6a8b19ed68886bd67a05babd347a0691e69aa207ba2ac9f56fda38af0b9d38f6e822ab3949054b74e2f869fdc18010ee628f97bd08d772119620befe7c93852d7164a4aa7e44d8f100cd3bf497d9f60c3a68e4a8426c84dce260ae79cbccc133fffd38e61d1f919e799551a88046f4b4a60bb3dabd32ffec0780a1ac5b360ce328174144b808ae31b3f398971c494d9b1e911e075b563ead238154a0}
\pessHexLine{63a9ba83b1dbb935213ce7b8c0cdb366b2ffbe2d1393ae9120365fb078a23da13e32d2fbc928782b9e66e56031ba0bf1be8b55584607acf5069d406d48ffcc5e537a205b2b971583039221c49876b9398210f79b7390d29fa03b042feeb11fed0ef6f3c545cda79a51e61256fdc8763661aaec10e4540ddf6110b7e73c5058339888cbdd805b332877d72b07b1671b6d929634e660ec18f79cfa70a17607b496}
\pessHexLine{c8c2c3b1616465899dded18028b2b62b96f0a6d7f700103bd9ae85060e5b300461ddf3e2733823c59f715bbb3569c0f5f4701c00ab9d3307aaa77679085038c56cfa45ede5a07d08ce311071f8cc1dc2ecc7d06fe6396d18e94aa66d2f2adfb78099c34f2be92304e888ccc03c0a5b2c316ba585c0abe281f22693e6f22edb39d1a9598eadf10683d869f6430976ab3a16673b58c27a170e11b544f74ffcac9d}
\pessHexLine{607d04973957e379a31e317b77676e2de47c4d5d5e546d973cbd0bb214aba407d9dace25d090533ffc8b063948eb04fdc59a7ed6912f2776ed6c406488f7d8d4d45ee1d9a00d47bb8ce312ef1dd691dbe56ce63310757ae6b83a64e67b50afd862b641dfcf20ee25b69a7e47915da830108a4971afa3c70d14ec4a44e10b9f179c33ccd32398339830c7fe318b766ce00308bf6b7ca486b1419e8ddaaea59a9d}
\pessHexLine{45aea2a49da9d3eab236515350b93dc2fa0e333fccbb40c8e96d4073f6d069a2cd9347d883e69e5394e93af3773702bba5ef10b0f5f25b01e376c2f4bc49d3c102828569015b074b98bbd188ddeb0fdbb8d1c735b333080a8da47897d1dbe46c032fd7620e2dc0b85df71430ed59bb516cd7eb2020f275e106a5188fca05d590307d2a28a6ba8073a1f2653e2c73727d91b4281b03b6064c9562aa3b7881a2ee}
\pessHexLine{ca0eded4d195b53f543e148e50c4d4df6b3644755fa76f376e08fdf051d6146af7bfad667b0af73df1446c12d657c07ea47ff7b0d4bb1e7e48f9f7e8d8e34989a7a299ab89dcbab8a150bb1efebd0600fd5673f0cda6cdf50ec28e7ae7cf86c085ef41715f66c216d9d03ada4a37ee9b67986db389b8a27d57b8b3357f4ad12d4093284cea5dcddc3eb65082b2f94ae238cc3855a22e4e96aeec05522569410f}
\pessHexLine{369c41d1930e34a73e9979688d703a23e5723d8416f2d1a7e672074e4e6d25e0d99532548b6822495d50eec92ee3ba69eac2cb529d70563664007d8e2f047abcd4e6d9512fcb284bf5eb135c131fe6aa54d89a45b75940f47675636ca16998a992209b2e0f6973b09f7f741d48f3aeb6e3a143b6f9851d7e38a4c885d62235fc1c849f99794f9b5ae9f949d31cd963acbbd65a2863eb3f9aeb3b95ace88150c3}
\pessHexLine{62f5e7c30b3ce28752be182fbf127fa292e0e6d43faf611ab1a3fb70efa3cdc1c85e6fe4d770e3cfa4cd2b54b67b3e719ba37884b20250ef6e7de030463fd9196dd02654fcc40c53e9bd95876e9351fd011d11dd2cadad452e53c77be55059641f19bd58b305156384a59009d72ff9b00feea594a38b454edf2c1835d00326cf1b8f04e72be408cf6a8341564e6c898ff3bd247c524d8338057de04a3d502b2e}
\pessHexLine{fa69f4c0e14e157bd27467b3299d1e43ff9d02cb941607cb50ea78eb367c4496ff114e42ebc7ffbff935b56cd817bc82db33fc76dbf61fafe551f07999c1c5d6bee205fa92cc4d8649331ddd7f1d7b51fcdecf85162df97cfb74a29acddcaa74f126eee6ed54339ff031c7ddbe76f77987f8f80b1ba58f8803319e3aff2a9b22c6d0e1141a5a15d6fb59e6b2a283f00725e0cfda27ecd7ab2076d30f951039b8}
\pessHexLine{1ede98ae90e8cd1f541207eb0e4a896dcf8122db70f207abb2b1585729b42dfa70a2afb58d6fb5b141979337da849c9754c77ac8d4b318df9eae40e6b7b1a277afacc3eabe060c6f0307a26fe1ac6e78f28ee247540c77b8748d246be028bb9f6d7e65934cfb1a8a968d4a4557454427c7218f46f6f28943b2a40eb1156963df4532fdab3e5917487bcfb25cdff0e27c87dac3d0f57ff0b4cc73ad43cf3aef8e}
\pessHexLine{c56ed8e737fc6b14317879cc13f7f2920b53561844b66f24d1d3c0a42846993d7ad55a1617952c739c48112c3ae2609367666df39ff6eda342542bb3bedbbfade5f21ffb5215fe2d939c1ec3b62f3bb501eee4891d67c593b5dbd119eddecd4ead215fd1e53157f40cffd4d7293e8e0f6ce72ef46f2faebb7d6a894002efaf3b4942b1278891f5606865abd9242357b45dc0d1de8ca86bfab0ef0cd03db2b8e0}
\pessHexLine{79f6d5015b8c72d5bcd9316cbc4438fa5715796519368ac6e2bd6ef2b873f6a693a8efe9bcfa55274f6bafd576c1dc2777ef1f569abf431f7b74b1cf6ed6b30bc36ee00aaeb67e37f9aadaff01504b030414000000080000002100fe941d7cae0a00008c25000023000000757073747265616d2f504553532f5461626c65576f72645175616e74756d2e6c65616ec55a4bb3dc4615deeb571c8a8d0473e5d84b}
\pessHexLine{2717b01dbb882b718caf0b52b8c6aa96a667d44423c9526b1e0e5941a52a5b288a65362ce017b0877f727f09e79c6e49adc7dc5702f871af46dd7dfa3cbef3e8d3b32d564d263daf6ce24c25a0b665516978f9f4e2227c2de24cfea6a8562fab625389eddc1c1a7e54299d6ea556c9af1a91eb66eb79bf78230f6551cb25d835b54cb42a72cfbb77f623efc7f0a4486525730df220938646a05843224add5472}
\pessHexLine{75a66967d8236d28cddeb5e73d15490a72abb4962b88b322f912540d12f79615881c44a21b91412eb4da49101d53864e51014e845a0b5ceeadd5a1dbe68bcf5f9d5552d0560aa9e3e2105ea75255906412e9be3342117de4b386a4d89268803c0baf4e05320c17178fa0921b556be465ad32b9803dee8f5cc44a57a23a020a2bf24d8673eb1275217451d5bc0fd3cba4965e82d475d5f036fcb6d1b25ee053a9}
\pessHexLine{648d1acc701dae2f1a8d2380847150e42bdc7827ab1aa7d0efa3514de89dddf3bc5c6c655d8a448e0cdad9a928650e633b831d7e847ca9b54a0433645f3e219d3c5155d228dd4d24c190c097bc9721ea0ed9e99e574b1d152593db8ac32fa5a8742c85aee1c107fc6734e1954c3e9625aa91863d4fc4318a0acf904509fe1eb650c143b8fce35f02f09fe3d3eb63297f12c0c373f09f29240097dffc091e2bfd}
\pessHexLine{6b891808e0df7f059fa4c455f8f83c407658db8838789921e3abc70c2aa66ce9ee09a61e80ca51e5b5798b1fd78a3fd8b73f85fb70f9eddf608b2306970f273a0d0dedbd5de3793b0428c3efab3de4bd285fc3579d285f7bde4aae418b6a2335f829becffbcd50503062a2c097dffd3d5f407c84622b37e2f2bb7ff0cab29208f4577253cfacf6771d81a19eccdb7cf016f720b19b1c149cff0c76b4a10a7722}
\pessHexLine{e34d53810e875ca850d59fea0f7b26ee9d9d31c49bbc432f794a52a062143a2a6216dd078300022d413cb9aef1745bea23a0a729763b0f79d2293abc71dd5abd97b05372cf04decbaa8052ac90e8660139f941eb3618565a0736aa0f013dc3e85565e0e71d84aed6c7f62a7da835eaeb23608d5098c951430a648651e20363c4a65ca1b8c61431927401b7bf8139e6b67fd6e41c2b42431cf7f42d56e290101a}
\pessHexLine{e01c20c2a3d7f0f6ed5b7c36714212cbbe8314330976013a088a5254726b8114d97d6e2b00b331ddc1777412e37e703e336947b88a8f46d9f2a041e1a328cbec38163f2ad6516e7c55231a527c625ca64c0263eba67a546d8843b6523fae7ae8e2bb24c5302dad2971ebd03ab9d04809c719dbbd660844df4b2f8cc26e97199d0c27cceaa3c9d745b6e299f8a94667d2915ad7260591a0fffae7353aebb4663e}
\pessHexLine{5ca93833e53a3db59ae2cdab75d6abcc6edd86b5bb286da8a509becfe1ae989f75ac0883d71a22fa3b968256472adf1559c355c7bc340f7b8a9f38735d2982ceaec610bb1e8a63379f6064d6ebaf51d14dd431de2860cd22f96a0f6f0621613134ea7208cff8182582ea13ca418a21edf062105237716d662380b1c0c4ea0ae1fa66ce120b0b87f0505491a8eb2219bc994ca1e4b0b4bb9ca6cc9e00e9c231ec}
\pessHexLine{d2846e56d26351ab93a1fb4016e6aac41425cf83f10b83aba1420fe1fd05fe78e0c4d97eab1b808a75350b2c97e38a8055990ae99c389b40ed804ff280d52d60adb20ac96afe3cba99e7c07873a799a7ef1ab53b0dfc81162ebffdc3e84d5b60e9022561c67ade636671373f90c9b526de8643036e09a96a935e3bad2b535066817536a66faaa4f2c12182173f7432d4c2c2d8d4e04dae8b2649a589c25d8de1}
\pessHexLine{563a3325d81c708cfb4e4b30a780ddd3e3781d03cc71e2d400ccf7f157e7fe691084a86a85c5a2cf8925ef61e8267c876fd4d5efe8f046c09a96a063107653079253c142124cd1984ed0084793624c0e2ac1d5b9116a5828a470c4576ea66218af319c387434d299d70452f38fb3032e4d9f6abdf754ebbd0f1f901338b433a4dd2bb34dd9f984af218d319502a9a01970f9117f5eb5ee815d67527ae7b43f8f}
\pessHexLine{90c8a9c8ab28f472aefe0872130c8dcff32ee462a8eabea84f1595ef3cada721df7544ce99088fdb224a0f637b4a1250c940ace04a9e6d3207ce5dda8f0e0b24a80ddac59ab49feae10e1bc65e5b643368ba12a3cd1ac2067732000a816781cb6ffe8ce7f326919f68b984a6c603822372865aea30bfae8a2d725047dc2fe00a645c77b453d0edfcfe3014a2c09fd6f1c786354e923d8218dac6528f8b820fcf}
\pessHexLine{78b25799ac42ee4544a8a00efcca26d78e15ea4b90b20605d4bac9b2c876017c72906113a63d71b6a7793a5ffaecb5815358e5b385d56c3b27347b71e829a7275b677407e7d61a7e69ca8a1d87b23013e88eb9eb59ac17d766d76dbdb86a676bda8191ac1de719e9b549b3bec032c170e60b8887866f2780b0ccc77ddc10a68e0a66cd6dd1df177244e005d6c7a6f632cf4322f8c61bd43fd6237824c26266e9}
\pessHexLine{340edebc90bfa573efded629a6f1f5741b63129ac935b7038ac94227f3d318ca179a2bd3791b96e9b15689c8d8734a9bc966caa3f9d59205ba1a77836c8339c231afa395ab329991f796ce743afb0d6c314d7a50b609fb0a991d76af943e08a95738d081b3349de822baa628f94181322f5fcc65dc2d6ddac596e1805bed9a361816f1a1ed029798c66869eb995d51713eee69cc2f9da96931c5bb55c5f9b005}
\pessHexLine{7027325c9d8e8ec5b724e4c40c473d8babf4bf700a62dca9c4ff58cca6bb8589a27d92590c63241eaeba63e372022e261d995ef97f1d5dbe9f6040e7e0628f21f3f226c5ea3a270ac2120ba927541ab4298c498608133c1d0fb7a744eaba383ab40bd0f1d01d201ad3e72b8cd76af8b671d1d417338180455872fb26ee0e84f8e8e41bb4bd3e96129e2fdb2313ca83ffe85ec55ebe6c85aed4819aaef4b2bdac}
\pessHexLine{19ddc52ca09235cee37eb02e3c4a0b5d0bd8dcb97033899b0274a3f021882c1b3791dbeb16d342763bc778f6ca8bdc5ca030e77d767c740297770aff5c4bd9cc37c287c5e7ec2059968ac703168f27b3de0b66f7335667487dbc8b56c0ef817123252717cbd908a901b793a6c81e7bb95123e2a7aa90abff993a073624ce76741494d516ed4cefec62a72d31eb6d81d34535dec6b717940f72b995b9fe3fc716}
\pessHexLine{b3bddb5c995410f3729985139bfa73a1d958bb3f2e1efa3eb2ab661b306e0bd248be5bdaa5a95c76f1a4875e646ae468c0ae5bb6107b1172c591e6151e836a3410a6da1c44774f0c683045171fb8a8a8421390ac7c74354c7be2263ac5a8b695dba23a7add1d2f453abe106e638a58ad302cd5dccd59e3534a51aac97417684e0496aac9edbde1e94ef69d82040e62384d523c90906ef1e3ef4f640f3c844e5d}
\pessHexLine{63349fafcd488fa041d84537749df152c24d17105af1fb60704735747a8caf77ebd875e1cab4278c967ab663d3c170075925ade248010695b331add7e1407c5a35388c77f2ab9c6fe17f08f97d5717e63aa313163d6aacf2c5c408cba15f8fda2c3bb72019f57703e3702f8afeab0b676b7bc001fe9604e57c6a56505365454d18f2a2f418576a4503b2c2c2baf5964e49b830e23d23d6e667ec8c73e5a16eef}
\pessHexLine{ceb95d28da66c5758520b2faaafdfac5b0093a5f7b4dbce11084f7412cdaf07c8b454edfd01680cf7a114392bcbd3b50da48a603fe7082e1033302a35ee5ed8e30134e6f728e397900b93935dbe81808172d20220c476eb605df9c2106a483e94d546a6e1cf090c59a9c53950d9530eaffd6399dbc097708ca822f8140cfae0f86c7a7d9439193c398a6a915ea019af58d0ce97912399bff3ace7f00504b0304}
\pessHexLine{14000000080000002100ab3035fc740c0000bc3200002a000000757073747265616d2f504553532f5461626c65576f72645175616e74756d436f6d707574652e6c65616eb51b4d93dc46f53ebfa26f48589ec43eae59c83ab10bbb1c27645d90626bacd2687a468d3592d29266b5ebe4044555ae5014c770e000555c38710f777e847f09efbd6eb55a526b7666ed4dc5cea8f5f4fa7d7f75679bafea94cf6645}
\pessHexLine{bd4c45ccc4b6c865c5be7c727e3e7f152d53fe9b5cae7e554759556f67b34f2e7853e4255f300d5ef2b81279369b65d196974514f3a94ff38267cc2c7f29f38d8cb64cbf3edb16a9588b384264ede2a7298fb24f858c6b5119c06c4308dea8bdec550d399b95bc0af382306da3e6973c92d5924755c91e7e4cff0c00bee2f167bca8127a3d9bed2229904af6f692c17b26d9097bf787bf7cc7de3e875fafae0a}
\pessHexLine{fed3ef66b38feedf67bfe532bfcf9b8a672b56259c896cc581c915cf2af85dd4f87795b3284df14f0eccf1153b3f3f63926f44597159ced9fd8f662bbe0640518928fd8a6f4ae625b04fc6de7dff77b6f599b78bd29a97b0f45464b8fcc73fb1c7a2fa358fd9a5af57b7bd5576723a636c5d674cb0d39f33b16689004031074cec67800268cd9846fbee877fd08b0080defdf04fc6d392339002c0e4926f6dc2}
\pessHexLine{c292a7eb1be9b139497928d769bbd569fbe3e4942daf1489203d26e0670966c7f22cbd62171682008816e58b2a805dfe2cf9aa8ef967cf2abe70935748be164d2bbe7becc1812284ed19531f13d509f37aea585eb17ccb3791afe9f70fe5a4c319b05b73554572c3ab5b72e5e4c3b62e8dc3d3bb24c8dbc786ad29ad28e880bd8caa795a854202a3e961ec80d917400ad0f0650a0ebc7a0c7ef1066c76c4d072}
\pessHexLine{4e2e543af9aa8b153813b1b51c6b2b89769c7898af45553e1a698f50f485a34099073bcfcb2c8f8d6096f3255238e7e83c1a836f04443b25053e3b2c5123555f19e8eb21b496fd0434c418e6c1373d27f33eee2dbc7efd9a5d83e6ae1561a4b7be552eafc2382a81a15e2868650c003ffe476f98e17b308fbfb13e5d0a330434a0277964641ce7d9469ec90dea8cb0c2bb3889b20dd7bb9c769a8c2a083da255}
\pessHexLine{086941ed593a682253579b76e09641762610b0a775465968ae16c37c1d66c8cac0ed12017fca919d2262de4471d5a91f85559dd771ccbcfffd1ba9c0681a6234ed84ee348d89b0eacfcbabed5689b95305376c9fdaaab09401790fb5713ad605528aca4db8b66679c92e003ed0be11b63e9a14f0e73a5096b4d0c0073a760912a0a8ef94d9586a29486d8fc442161a411c667188244124202b6f6c6abea6a3b3}
\pessHexLine{a21fff75901ddd91255155f00a6805b1d440459c6f0b9172f9130830682ada05b8900ce2832e06a09c12b865570cac737919c915b0f31673bb2e3f300eb65593aa4c70e58540910f632930f92d0b03fc77beca8103d2c4c582d633b54e91382fa018010cf0164c16dee0d33ce5414bfb17088385c1c989a10b616644296f785c57fc71540a94be9b18a2f32990cdf111eaa9e7e31522ec6211b0064969e87189}
\pessHexLine{7b2e4bbdd6db6a89911937d08facf1bb7463438651811519f32244374120f8728359c726a8cd34bd6d01cbbd7b6ce92345038298d77b8e80229325a02eacc9aa6079c3332ea3545c8b6c03682e459528a58814b98472891ec1d64b16b3b8642251dca3a7c1ef70824fc977504f82972ccbf7e77359ce0dbea1dc1b2c111a076ff0ee18e696f80131376bc31752dd6e1c2250e0d2a50a3e3ac7f48cc03b9889a1}
\pessHexLine{f1f8c4942144247656e8604391edf2b4ae04841bf8ccf60190c0936f6ab1bb4101274347f8fef78395cb844b8ce9550eb108c53ca09d64be73bf6b19069894af2b247708650c853049b1490c9849efcd230a8f918e8f3db5e8ff2e585da29227501bc93743736de574a0c1dac6d9895822b912ccf939fe001bb6763c6db56dc097a5ca3ac666c18e802f7a893994244a7ca344c0460dc93ae0812d42858b99ae}
\pessHexLine{c0bad58ec13795e150586fe01576bca0ddfffe752ab0b4a1b5f0fbe56c01b158d714989d3768a75e61971c7a79ec8f45e77f94023274412bede92dfb3e16b4ecd116c1a8fd5319e413ca1d9882dafcd139f2cd3b74feb4e83c6ed02258f9a795beed922a109a4efde225c75e9c5d2ed80568a1821e9d3d87749ce519a2a92b8242679575f65865e2bdd9eabc82e40f854d3f524ebe31d96b8732def5b317ad75}
\pessHexLine{fb62f4699f006867252e03d419dcfe680e6eeb26a835b2deb640082bb8dc8238d040f487636761bb03a2fbeee8e86e68090c592d9f60673ae2ea96a5199ad290ee601013b455e9dfcab5e39c87eb2c44d70fb76f025df81d9664fa8bda4eedd0d0e90aa2e72199f7285d7599abaf411a3d18edf4a4dac9d2b1e48ebdc1c81c5a66167b180d29697c58d3f49ccc0fd83d34278d5563e35445faa77901d90e4cb4}
\pessHexLine{a2a1569431be1515cee7b288d27ba1c260a071e2788f37b0293ec0272055bebabf14d5acadf11f218ce48834cbd95a72ce62e8874a1143a8ceeb0ac78139c89b844da5fe383ac540d599f2374f7dd2e615a94a669af54116c11f973748b91d0252f58c09e84c82c76e7925623d359dbf245e3f8f2a299a39faf379018c45552e49459efbab385ff1e1bb366bb4ffa58c03c15473a11a358f6f977ca5e975e326}
\pessHexLine{8863916310dd43ef6d705243d1aa44571d8768e4e6fa8ef4e22634cd37682d7abba3e8edfcb5b3a12e8bbcb72da992bbb3ce16a13ba57432eb34341c956284afb3759eae2cbc3aa6b9a5b325330d755ca698ac8a81ceaa4255d9857b2d01a2c2eff0d062c76920017f354ee999b87e67d2f35c121d87f8b146038796177dd92ad19891c96e4a24cb615f730b3fc180fa4254581cb0e46a29c50a0a87b292aa74}
\pessHexLine{28a142ac221013456e1d5e2f6113c8bc715454b504ef543150f2085667913e4fd1b026dcea288abc5300d5d509803cebb663de657768e39b76ea5b5520b847cfba6e81947088b227eaca1e0d39760af60a117540c4062b8f132cab4d79a5a68c5051596524168eea2551dd120d102e937211acddc8a47007ad1fa81046519c5097a097dbada971f0069203e8dd789663c6384dc9aeca3d441fe289edfe88ecde}
\pessHexLine{3dc0e7531c6b97017f3b2f600d39e4b81a6e8eab867b5dd2be594ea8c784ef5b5c1916a1f2d946856d89ca9c14cb83f6e00356fd3d26551ec5a2c1d53f1f965627ad94bcc6ea9fddfca2a22f7aceb2c025fb3b5d21babf9f39ab357cbc3d57aa66d9a7cb09f7eb463a984240ae859568ed5c46f4199bba3332757e53d2287ac54167610e513b13a0e7fc04dcd0771d4bea5d03b2af60102e82815b99e76010af}
\pessHexLine{1763a199ec7f77ca1d4bcc730871dc03f55937bc4d346a81a3a671002f5a3725a4ba04bdb5bb12f70755c2c3f983a5737f5ec908a28ae72828db57fbbec6c6df1f695675c0340f7c4ffebcbeb0da5964e78c6aea78da176aa7daa3c791a36e5d09e1ed99b9970202616b783a23719ff552c599b9ea309e016971ae7d7745bf06510dd7b8ce8c3d0a5b9bdc3b30bd2bef996a465cc2f78ff5a93d95f7e478c58e}
\pessHexLine{8b7a32e556a1763ea811eab4a259f1ad4df3a6eb397a12ada60332df3ec693564983823798b7fbc3e56ecf37fefc813fdff0ea45b9fcacb7fc100f5c6d06f448fbbd546f9f53653aebf51774f868e60f02ea26bece256b80980790413a3976d601807e40100f7d9bda0f1aeab251a8cbdc873ab6a40c8dbda39d2908fb60c73eb1510517b0b0a27b0178efca334f9e9650184759cc53d5f80288bfef0ce89618}
\pessHexLine{a91d3c4b5356e6b58c399d7153bbc7228943b42215b1802e0e2ff731f858a469d49d7deb618d4b1d7b6dc24e29a30314329286146f0aeec128c0b5e349771de05907a8291c9d411576a3402264572ce95f1232fd38c9710d256d0790c37e402304b12bf8db06f6d03baf47cc82b75e034f8442e510a39d5f8480af7f03486dd2ddd9413303a2e8f206de7679f144c94af883512bf13bb8ff401fe53c541f4e5d}
\pessHexLine{68d3b3d3843b6ad2f78a116e5b18855bbbb2525a2bd4f175fbe0399dcc3ebad7c7cc538775d6812bdb3b6139769ca7ce2abc230e098d8dd35976a867478313ccc5b12ce96c40c8bd63c36c4b8832bdc993686b73b5a99bb7e3b79f90015ec249cc882ce96eedb447007a8655f26f6a0ec1adb5a9d24ca27470664b4c9e718ec13dabd2ab60f6f5175f9538badaea9bbf10e02400c948b67d2785c280e1880b47}
\pessHexLine{02e014255d10a6cb4a1fe958f9663e53a379f8bcb5185ac7d305fdd90a63358fe2048f2a76f8487d2e386ecab7404e77ce309831dc412798ddd009f606ffdaf97c6a6dda8b64aef7e39ad3b353b65dcbf9838169af0aed26c5782d3323e9e08c78029945403f5af5bbecf13c408fefdb039c3b13b2fbc5e0c0e7082558b1b10bd43d66eeae9eef5b4e5f823755f653c6b0e7a8a1b781b696c30e1486f5423138}
\pessHexLine{38e8cbebcea6079d114cc9ca9b14e2f864c1a9e4c0adfbc1f982ce22bba91c3a995a15154dbfefb2804d35af2b4be88d70f2ebfe9f4afe0f504b030414000000080000002100a257d4b4360800001d2300002c000000757073747265616d2f504553532f5461626c65576f72645175616e74756d5265736f75726365732e6c65616edd5a516fdc36127ed7af98b7db6dd6aaed2468cea98ba6418b16289a5c63}
\pessHexLine{e0800bb60baec4b5d44aa4425159bb777d3b14ed6b81a28f7d39e0ee7ec7fd13ff92ce909444ee4a5e7beb14c105d85d89228733f3cd7c9c9153cab429781455cdb2c813c8cb4a2a0dcf3f7ef1223e63cb82ff55aaf42f0d13ba299fcab26a34cefdf025bfa864cde7e056d53cd1b914512458c9eb8a257c584214c98a0be8869f2b79ae5809eef193e23c8a6aae17b2227150b28b4f39537ac999aee1e8e121}
\pessHexLine{fd8ba2d74ce52401febe069c040a4ee0ea9f3f7f072fbfe07fe34ac27a1e45ef1e1cc0174ce7af39f0d75ce07aa638544a7e8dbaf214564a96c05992014b74c30ae065aee941af0b24b94a9a5cc770f06e24a4488cfd66e794afe033516bd518c3636176fad86e74e23f82b5d1f0eafb9f48c708e01f102f0b997c034b38fd0096f62610602725b2ba04d968dcb2a6991372d81395ebace43a4fac6d6edde643}
\pessHexLine{e7d7b8fd4da5e0504e5b71d3d8b8e4a9ac759c309546d1a63dc6ca2f394bf7b3a65feed9b2a0198776af8455ba51e8edc91237d88c87f8232312d19d5a68e1e41405954c235c4b58a39924d5d96ee5d2c02abfe0296d0bda8eeab8cebfe5dbe6b5db7fc913dcf5763676aa3b63072cdc8e95203e26156ed886be09e1294c5aa44fe0935cb8ede9aa84fffd622ed6812f269344a618cf3da425ab4643721ad794}
\pessHexLine{7ca48987ec1fa347bfa1a785e29ae5a207e08f51650376a78fceb854bc8495546b4c86c54eac4e7033dace2d80caee345935623ca9a7663738850985468e7181cb42da3885e5258ace45ea02b132a16e02cc64b0892fb52acc48ad399a5aa12b6b0d79868f8c5a35323848515cc24ba7df0c3ecf31d151c5452245ed6e511977ebf499c1537b91066acd50f67cdb493bc2e8c62ef2a263c8413e0fbd35eee995}
\pessHexLine{1a714ecf6efbb86693603ac754dbbc75d73e69379803a319e671c26a5ed3b2f71f7fb0bfff9e55b3ceb299910bad6736cd9ac1b36a7b2cf0b41fa10bfeea77f0875125c8c3aa3f75e118de194fd87bce8c37783277087b7e0fb39338cf8380555860a51e08c100cdc08ff5ff278d70b488f62d90958791a45b91175bb876b7f4d0081c3b7d3c410acd5335f756772343f43b47b9b2e4e7ac47be4fbe3bc0dda3}
\pessHexLine{97eb501f60210f0f9f0ede52347c156f8345bf6e00898d33fc0ee0d8ac0a36311927400f8e0d216f2d265b04771b603a9ede8625a0c6a56c44fa86d8f1eac77f390234f97264be4bfc5ac33d38c2cf83fb3462eea6f0151c4ff18a26a160c2924ea39e443796b773550771c6904db315ddbbd40c2bb5aa9b93d09c6b38796138b6f5cdadf8390cb5eb971afb66d484c665532cbec5ced4deb1343577e690cd12}
\pessHexLine{94a9d621ad632e11b2a2c80523f983f47727d80e322022ebf2cd62d442406a06fc4b4af20b6ca03b2b1115fbb3d228a22551bf5caca6b6397faef2d74c73480ace04b0ce8dd899d34b04d3aef38baac8935ca3b35981b510ce4f6338cbf21a1acc5a05c607113d5bd750f38a2912b996ea1b4a15eafcd5659b3460aaa9c760932917e778d55069a333c481d69846bf6fd73eca8d0bc7bbd3b04774077e451557}
\pessHexLine{1819ee95425c6597759eb0c208c64acdaeebbbd645d023a35b5b25eea23d6a534be1e79aead3333dac3f6da2dec0b01b65146a76ed34d384a395aa0ffdae905c783a4e24b9e659655f164c32122c4c0097217dd9d99d0cac67a766da03744beb9afbc43cc77f0e590b2fd65d0674b57057657b812babb6a2b63cb44d435dc1eb5a8905bd9ed8e5300a55ac4350614f76322e9c8a67ac1f1d3fc8ca5b2568d546}
\pessHexLine{aaaafc3cc3f087acb4d57ec6c4f9a84eade237d7791ab3fc3c4e7952d4e6658c71baf04e0969d5355ce86b203a50de7983da10b8a4d1c2864a4bb88ee0b3197a1a3f626eb056f6d512a33cf19ba6bec3e9636dfe78f3600e0bdcd1bcded91f8e66687f204f6e14d5d3018adfd1491aabfbce2f38eaac8f3e344d26b1d076a36983507a477898ccb862526772dd6630aa64d7e002121517dc7975ba6733bfa5f0}
\pessHexLine{e021db33efdd1cb21e938787acc7c97b23776f8bc2066ba681e8bbb662da8baa6ec5edb7a9a58821c68aa746ac6491fa4ede7d484503b9bea2649f4751e50a93361a4af6b554ccbc0c24d5cd91da225b700d67e43c7c64000aa032532c3284f6195cfdf0efe0da87b51f3d72d7218aaf7067bbd65f65e67831dccea6803dbaf1ecb38173c1947093a07c9fd0147c4c1898c74716c69470ec84d5a4e9a66583fe}
\pessHexLine{19d0c7569357bffe6712aad3ed5d374942e997bd9a225eaf628dd0d4b4e9cc7d55fdd0d5afffb5b5e6131369d4cccbe252c8326705b8e35110ceeddf80fac3fcc0f40848538dd05cc598cf58a44589ccb8a271654a592a51dba21343c84e4e3120532c4d496cada96285929712ebd0121bd1c2d49883bd9aa7db1b6bd8e0f8f0f0d0365a0370e05dcf2a032dd8ce68efeb9e3e694a53e7ba437dff6470e5810b}
\pessHexLine{318aee9bf79b46c4c30774edb2ca9dcdadbce5b63c5b1d1e3f185d635875a0d9aebc5ed1ce2c47abaed6db93e1f629aba7bd903fed9262eb06737e1a539cc1531ff7b3ce8e5ef21225b786065343ab9139939dd115eceb9f514e7e10519d68c0e222d83958d90e8eaf3dc58f1d4d6d817286d597c2a2cf657f518090e2c0a5a13d2860999b3f6e88a468526a06db5e135ebc40bad018bde77c665dc430a5733c}
\pessHexLine{40cb68933fa819a536153942e0585df104531e3b4fec5059d21202b5a2a81c1d4de8c582f8c42301afdab83b0a182d398eff5ff2ff668d1b2d3ebaff5e1fcfc3757e7c8450c7c7ed8f77713c0f58e261b02b497fe4e5caa8dc408e618ead1a731fdec8ea5bf083e386d61b7d308c92c2a3ad892394301a6ded667e423fdace6657fc0e9664257e96f390258648627f8ee0e8fde1ffaef21b504b030414000000}
\pessHexLine{0800000021007c087fdc330600003915000022000000757073747265616d2f504553532f5461626c65576f72645365617263682e6c65616edd58516f1c35107edf5f3108a9ba83cba6453cb50491d04425aada402235228a4eceeedc9dd35d7b637bef2e2d959040081e41423cf16bf827fd25ccd8debdbdf4ae5ca102d4bcc46b7bc633f37d9e195fa9f3bac024a9ea8b426620cb4a1b0747fbc7c7e989b828}
\pessHexLine{f08936f9d144585cb5e31885c9265fa15439ce576db88fcae26e31d646ba497922aa956a1e0927a7d8281b159839a955927c7686f34a5b3c8728649b95edadf792f7e140ce31df920e8de0695a660d30a3b34028c03966b5c31c26d71746e650793792930982a115635926134561413a0b2273b528c0d65555488cdbd9ce024b542e1c211ce014cd75d29e9ac2fe9c44e3768323a9fc7e704628cb4e46f5a448}
\pessHexLine{ba3a473b80a928642ec8b4644f1b053394e389a379a172c8349fe810464216b5c16d5b67195a0b859881d3e0c87ca14471fd8c6c0c1ea7de27e1638c2e04b763b4850b2cf42c78764d0aa4edda595ba9c6ac569aa4f06e153023d4a1327a6c4469ef91fd40324a3b10d1beb974d714d74a939c95364db6b6934489126d2532bcc19f806c92e80a09a48cfee5b027c78f2b0ea136362c7c590be5ea7297e33492}
\pessHexLine{59887710ddf7482ebe1bc67939cfb13d19072dd91e52b856d02f99529cd830787e0a77e1e4bac20f5ec0d981548e86707a0e678f3445a622fff8e33e660415eddfbfa26f66de1604bec203918b5298dc52a4b0120603369146818b56d726c380ac270ee47234aa997a496dd17a11b5ac6ffb191abde5f9b4ddcc41264d564b970243bdccd1e4064765c365025baaa97e4a1b99b782ec89c4a7d3acc32a05824d}
\pessHexLine{69c598d6ce4725c711985a3da18025407fbdc0ebbb704cda117a01803d41a0c3691f5efef0cbea953e89bcfcfed7f51b48fb37701b763e85d5d73f954a3a49913cf53b2fe143b8f39adda61dc26963742f3a12efe665bf9f24146f6db06c7c1ce2d5df77310488e079cac2dd352fb4a77511f74c9a235efef8ed7410ed99c24e181d14b202af66da87de65881c05d0cbdef08164565d9494b641ade4489bf2d8}
\pessHexLine{732e2824653b70714d9ae8c6d4213e973e43faa832d338a8e853d8eb811866da107d5c0484d312a9921396b74441d08a087716ed1dfc35508dc281f713200469402a076b7d1c78ded23d7c95b5ba76f4f9c4e7d27f46dd204de99b71252c7ffa8e4a8d825e4c1269c6179229dea38b9fb375183636a07740eccd7929dc86df090c4662040bb9396700059f87ac9a2ac6efea15e642cf273c3fe5ed9a0fe03619}
\pessHexLine{8005adde5eb0ba1b03a2f67f1c868db9efefd0c2b9565d7ff942b4b1f48abbbe36d577499ac236a76382572786ea52da95d97537b63637a543e6eefe41376784f3862d67d71fb2100b35d7c62272c265986b7a5b06161d02e8d1522d596e49b0a9866bd277283d54ffde31f803ec5cd77b8fab90e9fb309ba0415a083d146846b1148e4a9d6ed21c672b8a1272a2ba035b64c8cf7c7f36e24f14b7bae4ab4a0a}
\pessHexLine{36950af60ce95c85e3609627d75a7a2d5875435f08e0b9970d79bad7655b8bf6329ffbe90d0b1636d9ba0ce68099b59d4f4ab343edc37a7e0f0cb584f4263072caca9aec426c1de2dcc1f3dd159dd3ee391101ae688511da25e02634aea21984f7551c722eacf8bb8d4926f80a54ede8aa1d317c66542c125cebedbb97dd02bd5b075f4706df066c408236c2c277fe113ffa1ed58a81d46da0357c726fa98cb7}
\pessHexLine{1a07eb0e1ac01bd1770584821a6231c67701c7a024135583e6d923fc9a9b2b9a3a8fd05e500df7d9ebc8c8121f083b4963c7e667d96ada1d3d226d0412d06bee293adf626d448cb03fa507661f76a22278f5659476b4b52abcf59d1a38e4f4d0bd709c8342065a438906d165a54912dfed705408a98ec2b3323e07173f3284e9c5446c01e1c6cf109d07dc0c149421e02fda80cfcee1f9e18afc74d8a1607cd9}
\pessHexLine{0e7dcc9a3634d290441b53bc7e228e45ee58a9fedef5d42ae18fdffc601661c795edff01a940afe30e1c723ae46d07b50a6df017ea9283420f316c18e89b714f40aa4ea474de4f3f4ae9cd439ddedb22797cab8423f8030de5e2d63f5fe3600dcdc99ea065baee963639acd06392283c5ecbea37be502d1199835d7ded2b64492fc5d6876fd06436ef69077127c663cc87ff3af0fe567fcc7287fdff23077aab}
\pessHexLine{4970eb16759299cc09e2c688c68c455e59cf93cd3972e27179db4ce9687d43bea0ca97b3949f58f56bd69f504b030414000000080000002100df1a169b070a00008e22000026000000757073747265616d2f504553532f556e72616e6b576f7264457865637574696f6e2e6c65616ecd1a5b6fe456f9ddbfe25b2155e3adc79b0424a4b45328bb5b285ab555b61489d1d43a639f19bbf5d88e7d3c93cd82c403}
\pessHexLine{aa963704423cf605099078effbf24ff24bf82ec7e34b6692099bae8894ac7d2edffdee5de5519d6ac729ea799a8490ac8abc34f0d9d3e7cffd5f65a5cabefe755e469f95f9b2542bc7f9e9545f1479a56760cf573a34499e39cea3f103e707f0385f15a9361a16c9858ec68532313e6689d1e30dc28148877994644bc7f93cd6a0578931daaeea120a4103b1aa405fa8d0a42f10c15a67c09793ac3265cdf82a}
\pessHexLine{28f07c9215b571e689f1e1635341a95554810a435d55906778d920925015a62e118b416eaa846e83ca22a8ea0512390ef33a33b04636f2b2f299ac5257756a904aa88c32daa38524aa550a240fbe9cd7065103a24684a586aff224236a918335a2d2e778da31391380a427992a5f40a69010958eb37a3547ea6b162fa141cad6baac54ea214b615a9384f069add22402922112367ee438995ae9aa50a11eeae7}
\pessHexLine{e9850e6bd1435ea0b878fb73354f75477bb2fa98f845f81fd6265f2993677b755d6913e405cb6ba52ece74f84417a8ce93a3a3a3c1de2fb42acd5c2b1406edd20147548582874f6b13e62b0da3733885ab3ffcd5854dac4bed8088ef149e2595819fe5798a4b2c715cfb54808f3e4a323877718345cff71d27d20b9219cae1a585f9bb06cce8b9d1059cc37ffe0667f906afc2d5377f1e40e325bc245b96ba73}
\pessHexLine{c4f15b98ce3ca83cb884c90770f5ed3f9bd7ab6fffc5db2383c6906f5c383d25a330dbc3b84b3f68fa90e90b03a7134b209d8251a55334301d3d67ee0cc1800a2e5d1835a67546ecb51b161e9280be914428bcd7ff4644ef238685611536879916c2e993343d79b476cbcf2438a29fa566edb615db88dca540828165c32221550869e806a48b46446e47315ba5e1e284f4c3a7053392823e325ad4193283924c}
\pessHexLine{1660d154f0ce3bcd51d6e8640247e425789250d82d360c9d561ab23cd3aee3e089bcd42b116a408b5d1e429da6d55e0b40562e1bcb3b65c18e4437728d815dba42394ce41df5377f8167910f0938f6f052671a5d38b9240fbd844d6262368c2c4989d17291f26b48114ad93b49dc1a4819aa4ad316dd24f58a41897dd14f850158c1940944ebeada8de8d33e6eed80ef7fa1d21a17e728d230b62f5dcb9a415d}
\pessHexLine{714c89e1b215a618c33569eeb788bbcad95a9b05b84bea3d7933f330955b5e47d7b36b34b3800fa299168552326924f4d4922b96702b4bd5b56074209fa36eb06034aef8fcc4aa7a748378ee1e315cd75fa9c28246e007c58dd7dfb95b5367e173d66cac4fe89be19e58ed9b52685dac751ad27cc76b3802ac5b67e950241ae0b812d0b15973a4481303efbff7011f0e549a52253286a7543d481a4e0cd60192}
\pessHexLine{89314da509665ead96ba1c1bca8f4dedf11e52832501d70e8b3a1d5370725455d52bd17d8226ab75a42374ca1c162a497524f5077a738a4b6a596aed03a6e97eac2a35d63ffa4063add0fe86d6e85a4b4531b65b5bf38c530c9da724e3cac7c7254695093018fb6a4dd866bec32c57ee5f2605c32508a4197c608795bae5a3325f6da33a93cd04a2a277044f39d00b9edbd3c3182a41a067825e07e7ac0db00d}
\pessHexLine{e26e80154b65e01630fdf4812b0324b6ed1e03232be56b5b50f4136361067179a3843bc14bd938db01cf517f0353d21b89944317fff1bac16cd6393e7f11081b087aa7f336fae8dc79fd5dd75d0679a3eb901ec41e9adc5fb022ae43fd31a795dc0458ade9409f070b3466ed7500d38fc412bbd7cd42fbdcd2ea2256d9524380f2c20a8018e92428290fd6ecfff966ba9e71acae8091b8521204520304bba0de}
\pessHexLine{0d1ca9bc078554922c02ec65201e502da25fa3ecb700bab6b4b5281bbdba49cb66abfec16d58eb6a086d3640c39adda30a9952d221e9728f0a79ebff44833633bdb91233bdbc4589c4f6f7a6c33dc5d88d42eeb4474f6cf33bda40366c909022dbf3204b780a5f9a668e4ee376a765a2102f2bb6576a17c2384f30b36dd387dd71a52998d7491ac14b8278879a5ad0765065d41e34dc303354e9608f19c6b666}
\pessHexLine{d886fae9cc365899077e444ac087a6d9660b9fcef6f55cfd6ecb6026e600cc3cd86e8b009d49f732223290342a4b10f070b5edb308909f53aee1f4f798a46d6b972da3aeaf0a6caf23c6ea13a3ad9bf19265819f850f148c8fc6689e3d6d2f61de40f9b24aae51894cca39d118376e4d41c13c0692f3ee455b525888e8d0fc900414b380ea32cd340bda09fc181eca915ef6bbad55caf6a479c6ed35462d4866}
\pessHexLine{f7d042590fdd053e101d7ad0a85924ea21128fe56719eba56574daa51a6ac2ea28b08278ab2a11d46d41721f2ab99feeb52ffaa14049ccb3a12029ccbd4de9113e74377877bf35536ab9fae64f3d9f1b0222e3e0316583728feb947a895ce8b2c2e42cedc9b3c49022f0684e93c912836619a1ac336953fa63518c089bbc3bbde4c6a572780e89a1b337c894a68686a33aa3db110dd9ba6345c303ceaf686c2b}
\pessHexLine{5578af67b1866d47a66796aeb71e6c86044ce08743453da479e2bb70ecde6b001a20fefe42d100d1f5a034387073782a79a4ceb99c26672fb7a5046a6b4de548d30266d26d26e60b1d92fc47bb2a03ce43ed5456f278137156aa90322d21213e68c027aebfd4e659357f0247ae18f92f69262eba7d44ba7dc4437ce406cddd643ca35f88bdb30f89bac8eeab5821e3e3c66d9acf02bb0c55800d0d34a629cf11}
\pessHexLine{d696c4614cebe7f872025fe2c241631f3914db96fbead5ef59f9f8f04aacc0e3b575d3577bbcea9f60c53ac0b3cb136ed1c88d03274bd8a56d0c05152ed0250bb69963f2bf34d0874dd32a8eb893b5e764fc6a31fbf9e2132caf37d4e18ba7527115b595d5d051f94c24deaa11620335f277e1ef4d8eaa76da7af5ea1ffb01ed26f03a283ed74062fb1f5d87e7120e6beb931d40e453c4619164ffd4c23ab91d}
\pessHexLine{5e34be4e647820e3f9987ecb378d2b329660f5b401c3fa021a3f9abc1d1488090732aef7577a25e3076c2e17e0fb6e3b41e8186a6347c8251a1a9a565cf6d036253752cc81805d23e6bf2808c1c86f03a4f922c0676a99687788db56c2dd22fda642bcabda76e8f9bf7e67c1abbd1358d2750ef99c7b032429465071e41fd39f13ffd8de8eda304f2d2ac9e7d6f84ff46f833edbcb3696f3c090b4ce90fc634f}
\pessHexLine{4012420f7e12ecce2e6c5c226f55f4730356323dac0561b8f0848793e6986dca470f9ac1f1eea9317728340f083ae0ab986cedd69b13b87d28cdfe77e018acda0e7e611acf1a46249ba00496e587e5f20e83f046ca2792be7e4e26c445957ce2cde7b89f617a5ad0e493f216e2a18fc273157e4d4d6198af8a24551c3738b3255553c2ed485d191e5ceba76b9d99618135fd44ff4697396c66877ea3d85f6fed}
\pessHexLine{fc12ec0ba9fac072ccf57bc45efdf1efcd178ce313aac346bb2a6917df3754a0e1ef8fa87a1b6da45cfb124e5c7ca29b88f161eb81d721743f4da8ae1f05dca8776a73fb818b81ddc8725fee87f13f6c57b8c63ee3ff6c708f95f1fd68aa435baba7bd5dce75c1de519a1d7487ca925c65ef7f5ff82f504b0304140000000800000021005f41e714b00800003a1f000025000000757073747265616d2f504553}
\pessHexLine{532f556e72616e6b576f726446696e69736865642e6c65616ecd19cb8ee3c6f1ceafa82080417a395c8dd640007bb5c966770c075838c68ee30019c80445b644c27c4d939466651bf02108bc571b818fcec187e40b7c77fe64be24555d4d8a0f5123ed2c020f30336477bd5f5dd54cb2a08a8561e4d5228e7c88923c93257c727179e9fc25955efac55f33195cdc08bf2aa32c358c3f5c899b3c2bc41c344621}
\pessHexLine{7cde7978f61b789625792c4a01cb288d4a71b64164a8149d285dd910a57e5c05f8085159808fd0552902282adf174501cbd85b3970f6d030522f1145eef9a22fca8748b808456018592e52defdd45bc482363f91d94a7a09af3ecbaab444564fab324bbc324bfba434748bd01e8d79e3325aa5226823198528dd2c57208977f352f8cf455e86309d4c26bdbd8f8427cb85f05063da250023104bf050e91cd5bf}
\pessHexLine{2c3db4d897d7f03edcfefd9f5f83c91bf88acac235dcfee33bf86396c516aefc99a99a6ac76ab60c80af20cd5201b327b0f4e242a895224b0414b4a64916ccb9143289522f56860373c39cad2365602c449a2113dfcbcb4aa20f37602eab94b9299b91b59ecaa80c135146beb69bb34022c24b699350ba36a8a5b42c9673a99cfd2c0bd03c1b2039ee14cf2c1425f2a3de4d49e63a32888a99c20378cf62f99d}
\pessHexLine{a21439988e145e0066d7301b2d90058aa8058fbf6a61788d6ef8e2676951c2c43a0423ae2b2f06338b03166f8ad22ea5284292e8fd19096a7e410fb8710ee6e21504c28f02615907c91622c6141c21f5c882698714528171d84907761c6e44bc8022d0d5bec35c7e298a2a2ee1cbb4f61b7b64e70060068fdae40ca30c452645d272bf4b8a17f70c02adfa2ea628f067b0b19ab86bb02c8719cee03d0291cb78}
\pessHexLine{af5475f063f6633cff5fe5ebb39e218307e8174458bc424a055672b8da11b3eb14e863da5853866b9d44b09b2c9fef35c3da8bab418686545526f098e437435abfc697297c8e0bace969e6311597a25e60f0a8fc4cf80dc1625020116d5b173733a4c76d4f8890903469663be3ffba4215842877304aa899e6ec64cb8fbd12a1b68dfbdafedbe33681646a52bb0cb19c95285f148be768b099a20363a511de79}
\pessHexLine{077598cdb0d634be0ebdb580902c3956c074796beb69359cee5dad1b4100e406aec262ae9ec58d8775a90e1d57898081e06285a865deaa0601e5368706451dcd09ee354ec62572675777c07f988705aa152af7e2ae5afee5679d03e1bc7e679e9a659f21dcbefe174c7ebb6951a69f282d6506a168169888aa8858f457f2a95cd5b4ca8c68b560bd3c8f5f41d8bc93401e64292e5eb5715c25850df8c749b2c0}
\pessHexLine{15d7b8e262e50cb77687b8bb153263387a7211780e55410d55981a6d26a876bd410ad7158179ef2b0b1499aa16f0c381a0686076016c2bde459af92e1d6fbd036362d9a37be707f6a6568beedea3a8a1bc77f7fc4efce941fc471a1f456b191e63b9f2c58b4f6d2c41dff3cbf33f9568c956b2b871b140c3db9895f82b6d1de973d53051ac8e24f7e30f9e6880703be1709e5111fde08951bb163dbb9dd84726}
\pessHexLine{2d32deb46a7629b1a376a912b971a7e3f4451c53217c116117635e5297710dfffd015e661baea2874babae7d8a3c30ad0253d851c5f2f6f54fa8479d55518a065374186e255221bd38da52a822126c501d6e67a3987a493a7be9953a2cf0345614e2968e77a92daa30e1f6c77fa3c965b6b9fdf13f1a80eb908938587a2c07a5444a263a3c0ab0217ba9ad511292121b7bfb52a29058b5a01e37e82c4e6b7537}
\pessHexLine{a19094e45955f212b9950a7eb7cfc46ddca024d187162ff86116f962676dbda35bde451561221cdd48dce1387d2eee6d891bd594667418e0e40601796a6c1872583aede186aa465daa866e70fc050e43068e864517050ed90e9b401b97c9740e964a9106b01c561504608b3989972b7361bb52942f2e60e9c4c2223f2bcb61fbd80c0ab5e1829e9e77b411ad205706d5134f6d1bc9ed2c6aa9856e9de614da4b}
\pessHexLine{1555041238a445fb58c7144c791e331734fb36805a390b044e6d6a86dbe52b41bab914cbe886f54a1acdf25eb025477548fb622fb5ea04568299795b2dabc119583f27ebd399acd034ef8641a70d25085bb1242a2efe76cf1dad63ab52a9403bb5ebbf4732981cd9fd8ebb1fe916fbbd1e0e7e07ef32089a225d61f579c0f3c24e753e6f15f19dca0adde588b7ef4836b6813d988506b6d29677b524bf2ea3e9}
\pessHexLine{10d2b2cdba461b37988a1886d24173d8565d1b0c4c4435e75765171208fb0d0c9b5323e9b01d90ee303ede74567d7343f0d64999351c6bcd4743d39c5bb8665ef3d3ddf9d6237a6ce6f58762a5cef8f44fcd9dc42e6660f84c4abaa0798bf3f1512e09b19f21a0db6fbf51f6c3876fd990b65a5bd7946db5ea4cafd6f39e0427cfe177348a5ab0ee1c7ecc0c5e6b74f41cae9b011d7c633157139b5103966332}
\pessHexLine{6ac04127db1bb58f68921ab7a39fd1bb4c8a5dd2b26aad349a03ad121204320976a14cf364d0f0ed7558fae28539b0e86ca813fb378b3bb437c4d55d1ddd7d9c8cdbefa2ac91418271f60f189a7777b669c1a87e9f87690b8de99cd39fa973de2d191c3036f44a87ea4eea7a116277da6ac96c2634b575f4eca6bb310576b38dbeaae7f6a8330cce7737f7eb5110e3e1d9195ca46584230a4f50f419857590fd}
\pessHexLine{cf2cf59d90eaac6d50d7d00535a44626a395da11de4ac8b3525d1a359f6b2097998ff32df2c06c166b215f61db8aba1722257604a6bed674eb1dd92615c5dbbd0fa47eab5befa8aee80ac7cbdde2876705ee10c0aeeb5064f4eb9e2249f31fd5485a1a94485c7c6bf5517fbcb96f5934f9f38ef596aa235bd9d946b9b280b5bf5072747c28b36477bd49cee1cad61af4e926705f251ce3f67b774f61ac556cd5}
\pessHexLine{47ca8f5f7ed643bd4e7a1d7143815418a0548cc37779ea2c0cd5df75eb9e9223814f421effd06e6e2212976454f016eeacfbc77bea95d15a5cac3127fa317ff5b1f89b408e9bf93d0ff483fdd5de4fa00e7d5b8d62715afb65391d6d6e5fff545f469f4fa9e332c75a55eac736eafb03be50c3666eb839fb9c3e663d00c246e6ef3637a1e67e2aed5ece6b3773d4d2daeda950df6e1acd05f69805ba0e3ac91c}
\pessHexLine{86415712631fa0ff07504b0304140000000800000021001abf6a48170900001226000024000000757073747265616d2f504553532f556e72616e6b576f726450726f6772616d2e6c65616eed5acd8edcc611bef3292ac8858cb9a3ddd58f01afd7c8469211038a63ec2ace41d850fce95976c461cfb09b3bbb2307c8c130926b829c7d0990e40972cfa3ec93a4aabbc96972389c912cc541e2cb6a487675557d}
\pessHexLine{f5dbd59a89ac2e98e7cdeba4e029f0d95c540abe787a7131791e2705fbb5a8b22f2a7155c5b3a13517fcaa64d98e458f455d2a5e5e3d165279de4f5fb09bb990ec12ec52c952c545e979f70e7ee4fd189e71c5aab880292ff1d7c112f786baace2f2156e014921d25712965ce590c67355572c03855f25a74deea5c40b2a962299f4bc0b152b062b5609c858291493f8edb786e109c450f06b06522f7a295f02}
\pessHexLine{97f82068cb58e28b0f8e5e4ebca7d7acba45ea5464acc2cf6c0ea94076524910535079c5180a7bc3b2034588218338931097194c455d010ac2cbb8baf5b426628eca11773981732d09329bc72a97b42ba25433d4964f45352b6e6973515fe5f8af55a212cb89f73c671d74d80d4b6bda93e49f57e21ab7648b1a31544293f2326373867f4a859bca394bf994b3cc2b63c42f2e0eca7a96a06e0823ea2ae32244}
\pessHexLine{11485934141a88139ef38a49248f135e70750b09c29cc9897770cfc35d664ccee394196bff4adbca75090f952e877daaeb2067b512b35889729b737992a948ccb5aeb3f8e69ca54fd81c3de1f8f0f0b0f7ede72cae54c262b4127da5055ec6a6c6d89f1b855f2fe023b8fbfa2fbfc37f7e6928fd4f79098b00eebef9137df100be8252940c4e3f8143fd24c50c5d869ee5e41a31fe008e3c0f5146b799b9bb47}
\pessHexLine{e80a6b06bedce011e01b571a09777ffc2b20c52924b7c82a8d25baabf1f58e1c12830b5e38a4977dc1688128d1d69d552790a381697f39e1f2993a01a4b88a1d5c3e43b3dfec969a7ef90bd21c9f4e91f9ddb77fef6812a2066b665d4ca4657bf7ed3f1cce67ca65cbbb4c824dfb68b67c0a397ee2da0ea77048ce5e1a98582199410465330b0ee0a823177741d0d274ac78a622be1f1c8d02be83a10c5020f9}
\pessHexLine{46b63c53a16385107619780faa35be1445e02f8d26c16e9d7ec6d5972c85a501da3c4dc4f4f358e13bbf63ec8032f701fc025f553c2ef80ad18fd3dc2447ccab0b4ca34d4646af4c598809292dea8cf239adb019199f28bd01e61412bbcdee83524f8743b6119b54d0b906a55de6ac62a88424c9d020daa7f019d359c599b611d260da47fd3ec5eda635265242796a1545d3f22058bb47235944991e5e2f612d}
\pessHexLine{564eb22ee0633886df90143be54439609b0dfc1682254c8389e6e6afadb9344e3675dc4cbb762e37128b9587d6f9fd700c26ba7c4685827cd9eec107f6d0c0195ebb825bc3dd26a1468fd0d8446b12aefd326cfc4b09f4af487b5908f867321359c416f8464b876925e721e2f767dcab4ed993cf140b3580d67e574c3d2dd82c223b52c8b09b38555457afaab3eacab1a78d6c725d72b592dd28d329381ea6f0}
\pessHexLine{d705557b34d9a081fc84e24488625b7a929304f91887ba268752f84f6279a2ab7f1917758725bec3dfe7f8771b4fbdd2ec9ea0d5d2dcecb166815bbcb8be0c401a2eebcec844c3602c753475956a2248f3739c51b33389c8f1467f0da3c2af496035d52dd908fb8ed6fb30ed67a3164ada49366c0b3655bab1d8aaea1bc1dd61d253751a63b5b16c252b745337ee4fbb59fbab06aaa6d4ad3004d74a29a3ad2d}
\pessHexLine{799be2980ad8fda0aa9a59ef639267d8219e63abf66e845c23352eeaca08b6c272bcb1629d625df97a8dd4db8ba8534547f346b2956ebd566d1eadcba928b2ce5a8a67ec8631754c31179e7cd2f44e54fa9eeb3380eefb43a0c29e8ad93caeb81465086a29ac5350d71fea8301ad917582d1a9dfb6358f4e178ff19c4145a584fd74d6d6a596dbf64c65a369d362d3567e89b9fb43eb4b137d88f16d41e9a788}
\pessHexLine{25a2621cda4477001f7fb541e4c4f49230a44a8768e5c408414419fc57f4031bc443cc29fafcc4331604bddd102495cf98c263a03f299894e06be0499de36d9be287a3eea683320e29461110181e06b8fba31219bb6d11e3418055d515c3d4f26d6bbb386c5f777f54b5ae78d6851cd01e6edbf9e12ed0f657fcd1b0e2ad0c8f82ed840f8765c8282222a75f3d67b2c69affba5c9fd0f481a0f563301c1eb8fb}
\pessHexLine{99d48622ec4bfd68833acd054ff7e6de81c13d3f98308ee8877c27c1ecb7a9c1d76d1c469c4d5e2d493031ec4ee1435a514d8b01899a827a6efbf1ff986c7dc6a7e8e83f714e9126f136071bb35fd8e4b03e7588697ef35d2fe043a7f308db4e82fa429bba07cca56b761712ddd21f6241a324b7159f06884d8cfc6b6a1b64f3a27f4ce921b8091ca3b3abddc30d8d534da9cb6dc3c210d0477f3343dbac3892}
\pessHexLine{efed0a975760831b4cf17e43624baa0bfef6743c44d975886694d1f70a8246bb82f9a18746d48c9eb5a9ac59d9ae7110344707598a34a2d4d5cb558741b8f5db51304e7b3c427b7f07ed8311da872eed60866da5de528d77d11f8fd2dfdf49ff60947eb7fc8f901e158f68d8698e80e6a8f7ecf9e0b92fc1830a8b4bb27954c8040fb0970361ade3f1bf38aa9d8af57d04b5c3c70d58e735f6eaef8cf57b8bec}
\pessHexLine{358a3f04f6ff49609b66ed7b09ed7d63dbed27031a503d93c91394ae09f4f71ae5ef2dd65cad7e88b6ffed686ba73491bef4ebcebb7784576e5eddfde1f7d0c4d322d4334a79e90cc907476f7a87cd219233ca764735eb85cda0aebd75191a8e6db9877166aace958b1eac9a59b256e8da4c7dccc5302f15ab662ce3c440c71f5d7cd0aecd95b1beb2863c96f62e56d14d6cd6b9c1d5747a0ab499e34455d151}
\pessHexLine{7c2cc9e58bcead83c17ee428b79759de36418e4fe1ac5fd0e3caf1007d67e1662f3885ee4d47e350eb755aa8d3fe3478f59dce54dd81767796db0e0b0344ee6f6fdde16d8eaf0727920e93ef5c6bec8482ac3030970d7ad747b4805ef503df2ccfcda4b659ac4b52f7d660b04c25c3c7bca60c8ede23d82ba76a092f727979d25ceb746ee1300422885ab1cc7f03f9e81db6ad8da47deb8dc0094664cde9523f}
\pessHexLine{8f4a4e8b7ba3887c19f68e319d37b6ffa177d6105a83f6898ed7976b4cc6f018318041e54d11d8a2a4d389e4290a5ab5977fe8b474d7675c75df2bc19529609b1f4828523db98d4c15c86dc6d9bc7400f8d73f6dfecfc3eefd4dd8b902b874965a15421b5a91059e6260a27f932c84bf5370a9de8eed1f5a80e332b3a4f437c247d77b5cf8235927061cad375dab0c99c384348d2af5e42bf03c2c41dbfeb7ce}
\pessHexLine{bf01504b0304140000000800000021007c55a3da7c040000a70c000027000000757073747265616d2f504553532f576f726441726974686d657469634e61746976652e6c65616ebd575f6f1c35107fdf4f3188975d7ad92885a78803d2d05695d2a4ed2182889293cfebbb73ba6b6f6d6fee1684840442e11509f1d81724e073f04dee93f0f3febb5ceea294b41029d1da33fecdcc6fc6334ea6932215419017}
\pessHexLine{a354729259ae8da3670f0783f8589b64cf4837cd84937c30d80b82cf4ec43cd7569c52a36f057752ab20d8de7a2f789f8ea73a15c4ba43941b3d312cb3c47596cb5424e43429e6e48520232e84b172841313e6840d822fa6822ccbc4521b87f329cda6b0095b195300b534639670568e25546c91e7a914961c4e33ee0a96068d050f4ba9b42ea68148e12ad475e1f2c2d1483a0b47057d75f402bb52c12fc7cc}
\pessHexLine{44d4a21e31959077b00ca4f207fcbaf1469b975e89a4450cd6692392981e7b5b5c17caf960151746c123a8a4d209c3d2da8f606b3b807799b039e36213cf8795eb41a073a16855f4ac2693062e8907ccd52acf0b9052647be9a45eef3d79dc425c2011ccd3fbed8c1465646897163ffefa1d9d1c8aaf85d1343b0d82448c11c5d8529843dc9aa80e4414d66c59481e490580c54fbf545f19fdfd5bf5318b6837}
\pessHexLine{20fc2ce5f0207e01d4b0cb621ec54c4e68b70fcd71a1e89cfa9f50b822af5d68cd9d47f14e14fb645cddba1f5f80c7d51d690f1c1805e1002b5c15ae0fa9a980bb07e57dedb88cb934bc40cad7620a2bc7f3a6ac6c140428435444d67830440d29371ca13092b7a5386c825a5a8b2bf47d8dcae2cc24b4f8f9f74a9368e73e7d8003f833a37bb483df8f3ef43bd52aa233f2f23cb64ee436c29e5fa23efa342a}
\pessHexLine{8130653033f5cb350a5603ba958e16cb7ab0567b68e53708a313722fcc638e386a60480a35d669d2b088b5cec4842dd9ad0d0c13a1b4bb7b9a6b5a51558568f554a5f740ba2f05f7d487e72d409b065fdfad5d66ad9ca80c8c508d12d1e2f59fd769e9d12a2d74be78fd17f59b548539d288c26edc58bf040776f4f9868b5095684729d7c6a0c3c1c8269c37bc47db5b5b54a79bc45cf0c2f776b4c2344500af}
\pessHexLine{00ea1be895eebeec94751f645e9ff4d89fb8d2362d87844f973d572b416d221912eeaa1ddf358df05db4aeb498d02cafdd26f02895b0ff61c26b8d39840f34861953fb35c3261e38dfe2bb3b555da76b89465df0d4c65579df43c53468539841ebbdfc5e36366b90a8b766c308865b5551772cc154382aebca8f484634a73ead551c048d15eea13638beef578f8cce5abb14dee23c4cfd7f4d6771f947757e71}
\pessHexLine{f943f96e68efb5376bdd7786c74279a84dc6526827746418687baa1391c622cb5df944615ce7a8c3aa981b20402dcfa04e50ebf14b3f9dc2e705aafa8095300036308724c7dd1a46f18859691fbe2ae4456ccb2c03a15177e389de16ad8c3adae0db5a65fd4b9e8864d5123ea6373d5d5d994db52ba94491de209a5ff7baebad37dd04dcf7a3fac176eba8f17dac79c19557980edf25f09ccece3ae43b77ee28}
\pessHexLine{ea06ad1e3986f83133863d2a7b9887bceeb9d3e665892f1cf7e362b7df4e9f6b03b9eb89b706b2695ccdc977a7ba77c0400de61ddaf07ee9a06ef2f5d3213c050a9ed3785e9ee3cbe23f0a86f69e9674b232b34fa9b0524daaf0a01908e0dffc1cfe07504b0304140000000800000021005ba201c5d50900002222000028000000757073747265616d2f504553532f576f726441726974686d6574696350726f}
\pessHexLine{6772616d2e6c65616ebd594f8fdcb615bfeb53b0080accd4b3f2da4d52c0cd06b537ebc6806bbb5ddb05ba980a1a8933a2a391b4a434b3b613a387a268af057acea587f69853effd00f910fb49fa7b244551b266b28ebd2d905a433ebef77b7ff8fe70d765dae43c08aa66918b84897555ca9a3d39393d0d7fdbc445ddacef3ef8f55d29ea6ccd6b911c97aa1ea3ed110d084eeb347c1a27d808ef3dff822722}
\pessHexLine{e5e13d512ff258d55839b9a864782c64d2883a7cc8d7eb58858f2b2ee35a94850a9fe5f507e577721e04bf3ae31755a9f89c59ce8a27b41b04370f7e127cc4ee3295c592a70792af84aab964b1538e55b25cc978cde22265a2560c489a3867f7ca32e771c192725d899ccb2038d970f9928942d5b2d1ec99e471aa5859e42f198f652ec078292e20672bd23a63db52629bf8c655c50b4dca03c95593d7213bd6}
\pessHexLine{8cb5168c5fd4ed3e4be224e329830766c0c615971b51ac589ce74e88661c064fb3460143c5e31a074401c5d63c15f8c53671de70c8961c044b2e7991703563455977076033b05764a75a72ae42f634e3ce1c59acc032e5049c173583479e73b2ec1a512412ab17cb05a4c25c7062b0b04e0342b836e76b9c33fa6d616d1c2091708fa8194454d98112af385b944d9186c1c1cd2028e23557559c701384bf879a}
\pessHexLine{5d143e31c082a00424a612fc9302d5cac4422995d9a0683a8d47a38ad9606a719a03ddb5a0cbe0fd84ba603b581c5c9d40f13a2a2bade43abef8121eaa1730af62b73f39a4ff05018c48e1b2e1ec71c5265b56b03becf2cfff98b26d06bf048c7d8d184350b189761a76ada9b753bb59bd6413553632a1cdfba26085d9811ee4d0d1bd384dd924e74bf85bacb2babfa99a452d619bdd146b84a8a810d73b2952}
\pessHexLine{b12193eedc9708148a1fb99b2447f4eddee5e7740d77ebc0734e1ac076a9d0f61fa30c52be4484e9ab4ce1440eb0e69f2cc8d4d89a7a2667778e98c0095667088d5b8ce78ab343c3e6711572b888bd763efc864dca0a9f702cd6a6d683aa15cf2efff2f7ce997d29d0611dd749c6c0806e87d6293481b061479fb34dbb02ef0bbd60780bb36e7daf77debc79d34a16c63821b95fb017fe3976a3fd7c61685c14}
\pessHexLine{0c090f06842e1886843f1b10da981892dd1c9075a131a4fce98052478825f2bdb8651363cb10d058a7bcfb7c31b586305134cec2893d3a7272ed311b5d497b1231d19227d370c5eb876af1053b3461e2f8e868711ab441935006f183a60d181d1f58f17d1f39a7479e9b23c270d8b936322bb76ec305db8137eddeed8fbb3de7c0f6dc27b4c7fec86ef7fc1619999d7b2cf9cf3f6dc91143bfe8d86aef589a4f}
\pessHexLine{bb656372bbeea1b0368d1c5bbd15c0842544b6968a743dd873c9eee0ca189b5efeed9fec63e2824b7d83dd9a6a84b8c08b971098c5c8b8993a07bd814ed403c247711d56e536ca7964fe410299d022165493e85b7bdbf1ca45a1998d30d2121953287bb1e907ce8861bd2de7ac5154be076c43f8aa506e150e8a609e65cb97a2308915c208aa7ff6cbcf3567cbd8da69aed7cb355fc541b0413f132f72ce5e7f}
\pessHexLine{ff1d303e7d59f16fd8d99731da1e5afdfebb393bd335907e9e9cd302f54607e88c5c9f633a2c563675d5e82e817a8fc2741614e72c2fb7547258b944dda7b628e7e834a8170919aa37453bfd78bcfc1dbe5e6f9df762b1c2376a27c4e2864af323242a6c4dbb9f941b8978eb4a237a1745f635a5382c97f70b36593605ee9ac9b15b0492363db0206b9bec2d424ad347edf594e65e8273b8feea986ed9b169b1}
\pessHexLine{9631d6f56902703f2e44010ab60857d4422d4251a0e3abc917590bc43a1abd962c012213ceefd63b162932c4091aa08810cf0d0d3a9fbaf3e599d539cc48d8bcbb06ce841178bc8b1927c255b68c3e05fb4c571d2d7dd27966a28b1c7688a1d4c94c6bc28cedae6a37670d4f792764e6b99404ccd80ebb68ab4402c61d4479e711b24fb4fe6ae639c938068ba37643bb5ac27f57379db1508c56785550cf8a6d}
\pessHexLine{5c235dbc757bb0d7b2c4c84af4385c7efb2f709e5dc5ee97dffe9b1d69560031a850fb994b1c9d76d5483897c8ade70b8aa3b94b62649443c26f886d0261f88c4cc2c95e690d8f74b9f9ef7fa85744aa35716e29526bbffdc8bc58f7b49ae138fedbce0df71fcb317b35637dae5b97d1308054602ca5006b4a5cfc82ea22f21986339a6f90c00ace5344725d22c5d4a8767abc02c546947aa63263a2d289cdcc}
\pessHexLine{7b0d46a953e23c29f3d48fa6edb09ff7a30d3f915047521c36ec70a7fb45da7ea09e188810004b24b9d2774f7ff929deab8c678ff81f383251ab3c0d70a6cc42b95c2c648c89b56c07243d0edaf1560f606cd1881c85de4e8625fa07082081713b5eb799dd8ec134c20c6f934e8d5ec73b5475fa5601d7763499fe0a9d701b027a66d379489fddcc7a560be532478c0cbb66173f8452ec39e235d4aea098944f}
\pessHexLine{621f9546a8d156989401de2ad4dc55b8e18961fe30de2e9b1ccab7736928acb8483358fa3ca7d40b39085dd33e82e02e36890184b6bae87f5f98e3ef8d06fcfb6806e3c108a4d36671ad90c0bf0f6930888c40fa4d935f2b24f0ef43ea8d3c23809e81e05a1191803ea4e17835866a5d5e6f3491803e2a6f94eb03baf71c2c52b418cff2faaa98baaaaa17f0ffb26d3a0cc67d007d817d8cfeb0b803249ae7ff}
\pessHexLine{2bc693f3c1adec0fa67d945ed3256ade023539cb8cada8fd1333f528f46051c1a357543f26a68e8405faf9e9b4cb961f2a26fac09c46ae7973d525d24f82ef5f624c4bd7152ddd731197b29a86aeaa865a1acd7383a51b6ec66c5b2a378db912e55528d491eea94ef82bfe338dd7dd3a60b376ec9db99aa04d30d3b3290a82f6cf0c2e8e003f9fbbb73dfb2e615a9b3681474d5599b1bdffccf7363152eb8078}
\pessHexLine{f8c8e31123e90d88fb0f3dfed83ba659ab0adaba3269076297bc2ceb3db7ca7f4c7c7f91c84c5711e93f3d195be8847195a3bd37a7f6ecc9f9558e0edf9dcc69dc19cf01bad37be03dcd2f45018a034a38fefbfc8a1ef5cdd33bd77fba204335d419da191fc1a9fbbbb76f61524aa95f57dff9229a8bf70eafa2bbe72ec32a73a72ffffa274601e00f61b31f9abf34e2e1b4e520496f7ab2f27ed4acb727d3cc}
\pessHexLine{76a62178617c082ced43b3013936e0edcd4626660cce68d834fbc0edfb85cd5bb23bdbda5c76243691c9b6e624595cacf81e8b8cb4cd72da5a64c7e6c6bc16788e8ab4309a677d7d7072d6829c0f5f60ec33fdccc6586bbda8d08770e352fdc7a008531dd22c455a489f515ca45d7a9528a8a3a66cdbf02e82dca79a0e6c60f4b2575c91422e9ae958d69d736676297b2780b6e9be2600ae0cec04d0b6d8d704}
\pessHexLine{c096969de25d437d4df2bb52b31b42db3d5f13045d7a8cf46170f76b1dc5f9dcdd90e10bd8acd7e9dac5889fef811ef9e077e09c7b35ee83824485ec63eca31905bc17a32ba61ecc1fcc5b233d74d4a6adf1bd7d59cb3b617513a4738b34e93e65f769739a7d1b4b508546fff6d4bd86b9949725f3204057b0efefe7ff03504b0304140000000800000021004c6f41c4860d0000693100002800000075707374}
\pessHexLine{7265616d2f504553532f576f726441726974686d657469635175616e74756d2e6c65616ecd5a4b731bc711beefafe8542ae58503ae2ca6725122572859b625cb92632ab12b2a7a6b010c8021f7a5995d82b0ca9724e58a8f79558ebee49054e59ebbf34ff84bf2f53cf6012c4899a46dc92e02d899e9e9777f3db35931ab531104653d49e594645616aaa28f1e1c1e469f146a76a064b5cc4425a74f924a9e8a}
\pessHexLine{a179f75391e4f764f5209b88d94ce68bc08d26694abfae93bcaab3837411dd2f9488ee255a44bfc96595a8f57da9a6b5ac2e9dfe5e52356b2e9d7c58f1ec2785ca92547e2e6641f0abe7e2ac2cb43822c7bc16d34a167910dcdafb51f063ba5f64652a2a4173893dc4de0a7253d2084e454e5316915ed8fd48d7a550a028998a0e82837c4d531091a99891ae542217cb6a2f95b92043ab54c542251965c91a7b}
\pessHexLine{a7d89d402d511389b96a4d65323d01a3455d957545784aa9d455440f2b8d6f9550494a9fdebaffe4e9b35bcf8af9bc48a5a5fbe9d38f35554b8846e234496b083ee3e53a907955504250d84254767292cf48095d41511ad305f69539efc7037aaa926abae4c5113d5b0a5015989805cb229d69d640cb6d026dc9aa9e810c2f5d414f7d71ac1a49971034c17e81120bc823d4183b4ed39a5d84445e25f9821566}
\pessHexLine{b8d0113d29f0b5120ba1f61486042dd765013eb4d484ff732166627627c013cc9b8952e04f5e996de45c4e1336064fe4094ee36f40d2b304eaee5a568b0c6694531d057bb782204f32a1610131e4f4cec382a0c076d41ffbc85975284ce8e0e17b2e60cc4a47c7448af3fac67b590ba0716299f04f59c95eaa20d0a28a8bd248982567ef8b44551391c03d6efffc2dfe07318a9c5db0ae9249ca0ad2502fc8c1}
\pessHexLine{26bf15d377a1d87529285cd11d3affe3df47f8689edd33536885877703f2cfa362fee0452d4f29c4030af7e933cc18619ce82555c5bb758ee964d7622e269931c2d6a7fd414c6e065331af62cce0e13966c574f76d52f3d40d2b0e9ca171fa22084e119246b8972b821a485959bea0e74fc4ef842a6875c411bd471f8b0461809832ae00f3d7881f36fd5e961c17ca3adc1e87991225a2815d91551b11fcc139}
\pessHexLine{3e255acb459e612cd645ada0ca90430c4e6f54070ecebffc0bb5ba0be1e47e08bf98bafdc57a35e2b514c9510a2de54fa442a22026806523badb6c8547a30811fc584fde31b189e7ac9ac91a149709fc6c398389ee98ddcde09b20f4533f7544b7f0f32ef941bf9248238b426f491525b3590c1a63e21f599df28f98cd04dd8756b111521dc4b0537858bc888b799c9a541549fdb81a3bfb191ac56c6002e965}
\pessHexLine{b1a26ffeb3a2f3affed98832595391894502d29d9d8e1ae140eb02e17e6284db54cba670a031decd18ef65e61779baa6e7ad8dc071639cb151f3d8f0e37cec00e587738ac4ce2edfb187e9b1cd8726eb8020bc492aef82ec13982314f29ff1b599985b67e41472897fdda17b4561d2872d34ca163a0a73568b8bddb92a322cd1cdd370cbe94641e3e2cdd688b8632e89503936af73531da387cdc3b0c3e48a15}
\pessHexLine{cd944d88e7a351a378e40d04a1138213b7a26563c9898968c75e673fcf28cf44c08b330eca057e246509fdb91462cde60201466c7663952ef1c75931d932a30bde23aa35579d69912f14a72730b41d7de75fff0bb4c686e2f9d7ff1e59531f9a8a2d4cf5acadebe86ebd3556ee95245366b89629a417fc6d8c6d2bbc5564095dfb1262121a746ac7bd0b28e302fc2da3fffdc32513e3e197b94ab7b4b872630a}
\pessHexLine{1be7cc9e9f2893658f39cb8665c44235b9c9f3723c8a6eb749a8fb789fe32e0892c94489532a976b8d7a955aff1b924eb5c5071f9693dc05f5cff0193618aa1c45c050d14c4c531d69a038cc50dd0af008349ea14abdf985b5114396066f30084850e6cb447184b4e8c384665e1818a4a4f1728636ccb091bab19360247b4d139d71e61a320fe685171808c38f46be66ec88f99eae4b5286e823abd1700b8e47}
\pessHexLine{02d0608665972879d40df433581d7ff6a3db63f3b1df491c463ddd20bea2a29c904319c7598065823a20a323b7996ece68ddc932cc475f06cbfc6d5354db81350faced80511ad1b6d6b693d4e50a543c8c1473a016ac905934d74850a386410906c115b8010b2cca500e1e2251b6340a4363df51d9b774fa4b3470f9b26c561cbb15fb6ec5be55622f651a85f7d2649f1a8859286d1e719e863061fba3c036a3}
\pessHexLine{36185dc91399ac3849e616152bee3bb4e410e61cd9ed074c8755972604fb589603d2faeff5dcec31b200d0ee4644bd371c50ce2f1a181f590e366ccfd064ae3bde6915f0b8583031b2420856355ab53119b0a94e595c6e5f0bc05d9927a9eb806c23e693986e92d124e10ee83548465726e012930947b6fba7c8d1d683c34e456cb46872cf76d6317ae0e6a048eb1b4e3b2d49a7ec0bf28eb2890758c156ca31}
\pessHexLine{4f19a3d55e0032f4d1a421d6881c4fb9234b0120d9aaa9f511d7635d4f92f01aa63dffea0f0ebc5f87ca0a684f804ed3185a3d36ea0bba7de1f658b72ddc32737762af41bc60661fe3c6d342293e75f9418328946e0b574e76d578c5edab2b568c4d43a48f3a9f17e9ac87b17e615ba711c9912f979d081a71797086edf4005c7b64e3cad3a53967196400fe2d19df8d29b67e7d11b28887910357dd98adb6a2}
\pessHexLine{e7db6b799bd82c1bb76570dc36093c7ed45ad28a1603601795f82ee17378ec09780b1d56b3e8101d24aa41e4f7df6eac58659b05624cfd0241c750666398e1ece7c8b1f2a30a48159cd171afc5657d0e9d3a453d1d1d35253bece99441ca7551ff88bfe97596d982f7c06c63e33a71b87a6edaa20d00b059f5b90ce2d98969aa7ae72f36b81db1d7a1f885d3946ddee66ce3f96d81184525c0d07d464e149a29}
\pessHexLine{f0f0796a437f3b3e1b27d81c0a37d223cff586b74db1075d78f0cd7f7705313a9ed2229e0d3e77250b13a94ddfbd450d3029b67b7ae82dcdf7c91a754dc3750cb63529837ef9aa6d9da10019d8a199cdf106e08a9b03ebd8fc27b1cb91d79bf1b91d696522e658e656d9757eaf545474d2380d34eb331dedb9cc7c39df4027eeac89ff1990cd58de9c28358f9d61bea54ab8d3a5a442f048dd903299dea7618f}
\pessHexLine{eaf9b046725f03377b6aaf0e2ec5a774328adca5407b5ed69a1d3a89bc919b93348b659a4dc67472d467cc1fdec2884b9870d090ee6ec31b24ecd7e5ae2f36b407ca8dbd86312420ca78a326f40064cba5b343b8abccc5b6c45d58de625fd03efbace18f2e40afbde47d6233e6dd66e5b538e9eeffaa607a34ead86847c814ceba170e7b9d761c63489806f3da9357a788f8ac50473669f191ff409b67abc427}
\pessHexLine{a86a87cd61ce352b3da6b843936f7596e21bc052a8acb6d7036efe75eac0690ffb7b066e48beab97b89db2f69a944e1639ed9cc53df717498f8eba60c084ea9eae27f65a4b9c8969ed0fdc86ee12dbd3b972897a12bca893f602ccb4c6db0777fe0ed1a030b3bcea9e03f6f0846540e8d744df86da90bb778080a9d36eb38d9a0d136c20885df3c29eb37550a6333a7c53e65683f16e830fd0ed01b4be6fd84b}
\pessHexLine{386b2a6312e48474d323dccaaa30e7af6973640245492846e81d47416ee6c14d20c31bb5e6b509b9b37940f33386e6d7f48e0198d736533d25de507b7ca3caec5bb9e3b6003cbb3cba8134ee22e90c5f5de3dc23e73a289f11da3ea955696cf150ecb4d8399ced2819a020e8be3f60f1ce8709fcfe2ce8ddfb1fa40b776d689216129f6b8f3233d9fff2ef7ab86669c1f269f1a246f117dc35f1a440633f9e59}
\pessHexLine{a5624fe4330940942613916aaa757b1d659192686af8702cb9ed5faee40cc9d35da787bc2fdbfb820353b3c0a18a50152bc46dbaf38ad24e36e47fef8e02b7a85a91bdef190e469163efa94a20ce8728b36924b2b25a3ff4576ba638382ee05ba82a8f9335ec134d13086b128add3c32d9ca56636e5b093c5f691de4ec84916530b626fd9eb468663bcdd83dfc4a742073f3e3eeee6ed0aee0d99021a7db04c7}
\pessHexLine{11f4d6c64b0527dd2b05cb1ea7258ef0f6c52a84b5c16717eaaf2a5c0844fe1a0ea9cdd5add3e81499e10a86731abbd0877c656a041eb5075e37eb7e91c915d086e56a5341d1099aad2b78d988b57355d7e6769ebbc8e549ff44dabd44f71450cf2024cffa98de97e944a86a6b2406fb631a12cae6c8a3de36fe36c9aa6e4c962d3391dfbd90f3393efc2d1356d9a468ef8aec9abd53eb56599d5612e0d002c0}
\pessHexLine{31a19f1fc48d3b329bcddfd70cc94b9b0737fbd5a6b5e5ddc4e8db74fea73fb3a5c7c3d1fc26c20d9f6db269b4689dd592fefe24b41ab51b7015ee72e19f6e146088d2b99a0d5f39bbd1ab67b1f32fffe672df665fe682d88744e7bc03890dd8b46637f38742f6446b19740f4376106ca040a7a5eeba396fe842a37752b5b4e7a5831b9aa393fef47098e60eae4cd0fb0dbaef33f19a71af4ef9379e62b369b9}
\pessHexLine{f1021410488cd01be3a7fbf2b95085fd0650a74515e93a8b799a78f146f32c13595ce7fc8ed4f9977f5562564fc5437b026d3a7d7f2bec4f839dc3434e4d8926c96fcdc86a6d7a3af3666afb2e47db10ec88f4550f20f7e3e1e507ed7b22c6dfbf9bf860ecfac12ba6013b7703ea7763cb54da353f3da5706dae41477c9f72bbcd043d9161871f586ab3a86f86264d389fbefc18c545d7f0d9096f7311bcef6d}
\pessHexLine{eee0fd50ba6c1c12c07903aeb38bbe23b90d8225cc71f7ccd49c6afb658616d493af73fef021681db712b986b50c22f70eceef564b24aeb4e01373266d8af75e55ecf977cb919c72f77a3a1345c5a7b2d0559d825bbe3069df6beae8940a83517a071e3ee65fc3738faee6a3bee3ecb8adf84e4f41da4bb5dd8c316c69fb44afd30e21eb5317bc42fe7f504b030414000000080000002100c579044fa8090000}
\pessHexLine{8d20000024000000757073747265616d2f504553532f576f726441726974686d657469635353412e6c65616ebd59cd8e1bc711becf535410182025eec876e2cb261b5b9215db80600b5a4106b26006c39926d912677a383d5ceeda31e0431024d70039fb924302e4e253ee7e003f849e245f75f7f4f490b35cae1c583a90ec9faaaffeab7a0b956f56228aaacd6c25339245a5ea869e3d393f8fbf5475feb096}
\pessHexLine{cdb2108dcc9ed56a51a745147d7421ae2aa5c594dc1d2db246aa328a1e9cfc22fa259d2fd35ae427b55848dd889a524f822a4b83c495c8367c87d232a74c15955ca596c6437f486a4aa9b9ae440e0eeb8d2833416a4e695589323f51e5ea9a64a99b7a63b8eb983e6b70236b36e98a40a05a46963020bc16a2d2380d3885c865da08da4238aac55cd44c584f28bd543297e502e0aa5a680d9a274d2d44946f2a}
\pessHexLine{4869e0c5f458d535c42d71800102eb25f0cd554dcd5218495602d49d0c132a5543166aa32359e6f252e60c3050ca0270741c9d3c88a2322d84ae52087ac8000a0a209d29d6cc23b9f8a21275daa85adb8df3268fcfd3c67cbe803a64163f7af9b1c8642ee8d1cb27102e9ec966b64a7513455a3489aa8c258af4ea5391d6cd4ca4d0e3fb1fbccbffd8a627f4b00c354d590abb6519abc088d65a1ada5fad1434}
\pessHexLine{055c33019d08481d130483e07cf7127239e38eb6744a6ffefc8fb1fda0377ff9bbff7c019b47447fa25c9582466577b2bdbda5924a73047c2bfa1ae8eda16f68a42a7cfda2e233631ac1924def22c8dda7f7c654ecd22b7aea6f757d0943a5b395a0afcd197aedf844512ee6a4e12fd8ebf3ec936df99d9e516cc0e2ec28369225634bc57ab495a2a5bf0bce28a65be183fd95925e1b8538d2135ad3d9ef686d}
\pessHexLine{d75ac6ac0db7d38171ec8da6d60e126fea9e5e87f06023e4c964df0d1826962656f933b634a10ccb2253d8fb891c9c48bcacaad850bc6f99f177cb475c22dc6ee333fabd844799af8f64f35264b41d771b457fa3af6790df08cd10ecb7218d77670c38038929c7ba5459bb0b2fb23bf6f718a6404e4114154686c4d96954ed4a00375ff7d6e01d5873644f6948b653c024d08a1dd5f538e44d67b47628fb98d8}
\pessHexLine{8d67d7b8eb221ad9005e8f0cd5c5ab31523d5f75e1d95a492e794b5c2129f1f735259d84c639ee2ae28010d6c9cea8f2eeb676df8e44ae5101e9c2129c5858d39b4431674d0aec5f98607ffa1b528558a49d88ec92ff07098d97b380ceddd7f6cb5b89c737ef221d9f1f16ced78044ac07a53b854067c4c9b0ba9b410eb85280d01acac3f2b8383b0fa24140fced9f9c141c8a658aeab4e49f551c0a832d47f3}
\pessHexLine{a30be637a55e50da0a907035dd2d3dc7c49f2b20aaea879fc90d8626089d513f3158c8ce9296c0c480991ec69881def926cbee847324db8ddb30cbd83338f36b87b07267717efeb0d7c411b75ea28629c4a5a8aff9e7a5541b0d1377bd456b1ed35af424c5f1b9bc1a8eae3b8a59ed1b84e57bfa043b905e8ef7a4fc29ae6c58762e88b5dbcb43a0f1e0bab082b4604dbd61bca17582fd915353af608dcd0d06}
\pessHexLine{c227c555e39013d55bba58c2842d38ef545342cbb934676c825fee24be99dadc90f74edb5cc601f9eb5fd13d6e0e4dcff4477a1fbfaab749e036531d4cdf066c904276ae84f670cd8515c2ec952b599a1e3e8a382f0ff48b3f7e0fc9b895fd862e3e4df5d2acfef8fd942e4c33ce3f9fac7961afc76c3b4c0e901730e88a1be7606008fa6db4d8dd0cc3038e2256849f82d496271a330d9968b191b6c1b5e79e}
\pessHexLine{c8c8231ddf82940de3bbf1ed126ca18b542eb0f4f0b34f70023f01a71f64d8899f8b39071a1fdd866db6071128eee273f107512bda4e5dff76d5988ac9543bd0c06cb3d74eebbd73a2ebbe010d9319d56c4e3717e2968e19938e0d6a55e1d09beffe55f362e7e3349a6f3000b16f8ddc493936f14375dce62b1d6bf915ea007458c76ad3bcf9eedf16fe73618e9498a96e12e170664a318a2eca0214700277cc}
\pessHexLine{b6522b37685456b6377ffd16b2491a2d399349fa2dee4e8cee738119142ed1918188da8ad8ca538fe30594236929011c19a2c564379eead9c7248376d49824a96f172db48ead1e6f2bec0881084305ea7494ba2b5d858a9dd3708d0a0d707b4e0d01f87cd3c01d6ba31debe01221d656e8c7a906a10f13eb25afd84b3e4ce00438f9c37fc3f4622105a9936f4f838ce9bd32c9ec23c3ae77ee4b8cece450ddc2}
\pessHexLine{ab4dd393201cd9b26623cc76ec4e81dbc4629da87922f53357592d6f3e14ea7ddfa35ef53cca3080616e0cbcb1f97968df075a5863aab8a953740d708e5786d778cf49392c8f4c1e03ce0310d044b6b2e16d2a94de5dbcef67cf30b558c609ffb72522c87587de1976d39f2378eb04bb2bddd062d19f5ccd403a38af76a36acbbea7165b9a9e980e0db9aeda34be26f10b5def25cc11c86d118297697e0ae322}
\pessHexLine{2e78a680fbacae235da1d0cca57fe96b64ff89cc387eafdd73647da80cb67c8356fff9d250e5b5a7fb696867a61ecc39077b9cb6c53ad0d8f831bb67b96352a0bf1026f8e1ece33ce113635ae3f0dc72686ef9d9095c1bd27b3b449cf07c5c66ab8d796d455b4f599ae174213552e9a0956d101f6de241031c17cad55b4cd38ec9e1717aa0c3ef8554af833f236f0383cb742644d9322d17c23e6a0e47e6b162}
\pessHexLine{8e069ecb2c86bd478bce0249a556d7a52aa47917fa198c71701888429a564d20eceac1e76913a7798e7e2cb11ff386c21edebcbdf61a77f6e3c79840cd1f2660866a79ad6566bc97f3db8c93966ef84d5bc05bb12a4d92e23f23189735afa66a5367e24b8943ddfbf6a8ee464b3f66f20b80f98206f59ef975d6f69e1c8b5882d092bf4fac2386bec3c2159b150bc71fb55c2c1bee75795da3c8f3068af68afb}
\pessHexLine{53a99f3ac3fa89852ea4599efa1eb515266cef434b8e02a46363ed162e3a85ee0f14b1a7638f4e885ba29a03a57f8e95f69c0bfb28d0d816cda6417463290c32cf91d3bcc77c6ad2b7f31a7717f08d86e9016d27567bb9bc84da123967edb172ed72a5342bb414c9578c676471c5c802a03d8e8b0acda15129f0770df3c8527f875f8c7d3c39157575eb985722ef6cf0a181d21396abfd77da5ef3ea32483017}
\pessHexLine{0c5dbed5b016d69146dd9d2d92c8be230c5f4f707842bbec1182d84c2ce6a97fae83bda0b9512f68c66c4fb0b18bad1edca47fd12606dc9cf8403266e714911c616f7b8dafd8de1861b69413d7e11a8a2aef6d915eaa2dfdf09fad4973928ba349b296d0215e9da0a03920e83b46d0fe235b2b206e4c86e030cdf065d75b7f12a4af8951edc4f09d760f11bea90bff7a696abf4487306b520c4639cd6b55d8f6}
\pessHexLine{030cca7b5b9b414f9041296d54a17dbaf4ade1f0abd0cdf9a7b0cfb4be0286f1b157baf2c33de231f1e7815607fbb8e1388ca883eaa198b9c003f7cbeed6800c3776400310078a6be99ce6bdfd16277cf8eef75b3db55aaf49fd5b9965376913da7ec85ac998d29436fcf44bed5bd9cd7fdafe1f504b030414000000080000002100b23458ece20600008317000037000000757073747265616d2f5175616e74}
\pessHexLine{756d416c672f436f6d706f6e656e74732f42696e6172794c6162656c456e636f64696e672e6c65616eb558cd6edb4610bef329a6e8854423daf1a107b70a6a2b0a10c071d2d4418106a9bd2257e216d452d95dda528c9c0a14e8b5971e73680fed73f4d8b7c89374667749511429db697291c4ddd9f9f9e6673f6a6f108c8ac54a895966204c2238d83ff812be2d537ec2d92286a33c07bba94171cdd5254fe3}
\pessHexLine{e039cf39d33c8552a65cc1d18225198783781f729170a939300d29d78912139412120cee4f45cee1e4f1687cfadd380e8e4a93154a1fd6b6e08cb37930d80b82799196390f02315f14caa00093a69c1fe5b3f8b114265894133403dbbba342f1f8181d8bbf178a1fa5297aacfbc55f1891c78f847c565c55a61846db9678ceb5484b3e9649910a396be97bc24c968b498ce27ca258fc542122f1934216228d4f}
\pessHexLine{9919316d82606ff059f0391c0bc9d40a9262be280d33a2902c1f4c98161ab8d7ae83e02cc3e711ca14924ba307395b21c60e1304752a24d73065c264d3328789d3599f079d3185984f568479a039cbf1e97539110666cc70d01cc3949814e3adf274409b399fcf19e60f835082eb18e009eee50381295e70fc9026b8425807cce10ac5822b1b84c653979cb26c136053a879425b4120d99c6bac0fdec015570b}
\pessHexLine{e95198e4e49217de1b0ce051155915122a364515671776399bf01c1d46bb3e37daa83231a5e21ef21392a81208e14366181cc2d96ac123b8cab8e20100d93e2de713c4ba983ac030c6242917c2c1c96485175cb2bce4d620c095484d86da30d75ecba8cf47ec0a2d66121560400cc39e2322e86e539d3381faac93ef7ff90db042213c801f9da5c81b7928b41132312d2dd4a509a774a495c01648959173217f}
\pessHexLine{22e42fc9dca352da24608b558b4eaa99c20e345dd29e4a3e703556670d413c2e0a9c1352df43d711a38b29cb35bf0066e00d5785adc20bcc945bc26ab7de6185c3040fa24f5dc9239d75ce3cf643b8df406e08d352c204860f40a02a6a0309f701a3e7b0df19fc10d38b1b4095867e2d6105997d4e7096687cfefaab07fef7cafed6d8fce473669fd43477281c97224feb3a216fa7aa98db85d7a5c0fce03a77}
\pessHexLine{58d0a0692686e0ba9017beee2c10dfbc442b58cdc29c63439789c0567965e129a663d207d78d427e0bd7d255e15b08716414a5a98be8d79fd74524a3080e6d705de85af92d74e506ba4e790f906e33aed71c30670aabc00dd806382c2fe873131dc461b3a2c16074ba2e0dc55d2bb9d89f6272558d4058ab3eec8d2eb2b1af11721a0822bbdb73d2496d0153d98bedca560d2ea9066b19bf57995e4677ab45b6}
\pessHexLine{58e4ab6d7c698b2f5962da861a4a339785c734c385596df4285dcc3454738e770356a06f635b9b03073525e0868ac44ba9d61efa3aecc332dcacc5218650157468bf62c5a7f9a658e4227841cca2ba0a94bb971bf5a471737d31362268067cf103de6b707a515754316dddf0707d0aeb5e1ad761b4c5506a572f85ce5074533f8d7dc2ee560e19a3c4a6bcd292602fa9233543757ed1c9d1a862506af2c88b3b}
\pessHexLine{2c311aa304d64d3fa0784b51799492b8832aca450f7e2f50e013615881f8ef1f37e2481d5752c78deb562bd1ae57f021cd4671e9982fcdc7417c84a4071998241666ae8a0667c34a9f88d9005996c0718822ba50838542ca87f9292ca3dcdd7f240bd7277c6ae0b965f2f548cc69adbb1149dc8f43e50f75895985bdcd6c6dfef37b25b59523b2efc6237ce15e24760d4b8ac38f027bd08b2ce3fbf7fce17ae5}
\pessHexLine{20fa9086593041f7c52db4c3d01e73b745437ab525bd2269345c3b1f3747ef7a403fc3fdba9a36b5362208ebbab2f2536d9cd751549d6b1aef3fa8915d55076df98d9db74cae685c0be36e56c7ae994fd85556e08875c424610a53cc729ae996a7a819cd86a29c658ddec7294d6a46287cc25bd4faa5dfb457eb2b081b54d9d75d4646887d3ac1d83e7ad2f227ac49ef8e0b7dbbe4faebcb1a7dffeeafb0b267}
\pessHexLine{99075d3456d3328a9172dcf338a397716ece8be9b9ffe4d07f4ee813cc13b9fffedddf1f326bba5547ad9bdec9e26e6b2aa1db1b23892468ad6322e172809384d65ef9973e7ffd9e3b047b58658b37f5304b08abbbdc4946bef787741b0c1d55ee36eeb3f57fac874bbfd5e948d5db50b154fcd9ed92e7981b786c304de7cd6dd8e62ea6b9a925ae986d1bb84d927983cb1b287e7c9f2dc276f166ff1b78f773}
\pessHexLine{e09e701a7cd267a1c92ac326dd94379758535be541adce86d4f17ad436d208a7af6ee8b5f5bc1a72f4507b767fd7093f2becdb7175d05b736b43d8bfc5797a936e1db74bfdd6b7986f55f177e66ee136891edfa6f5dbf6abf2bdbd03cefc9b35d173addfe18dd7fd06d6941b1fba3da3abbc02e3d3b22a2769f99b556acfaca1eba34fbbfcae40fca48edbb66991bfbe601aad7327825707e9825bdfa9ad5be2}
\pessHexLine{f6effdd774edba3b028f519bb64753d7b85a5151d1c6cabdaeee7cd34612dffd3f196eb8dde61fa1b4f81f504b030414000000080000002100c5b576862c090000982a00003a000000757073747265616d2f5175616e74756d416c672f436f6d706f6e656e74732f456e636f6465642f42697447617465732f42617369632e6c65616eed5adb6e1bc719bedfa7f88302310990abc017bd502201a4a214066439}
\pessHexLine{91d526804133c3e5909c76b9cbeccc52648d00050a14cd5d1fa16f91fb3c8a9f24ff3f87ddd903a995adba275fd99a9df90fdf7f9ee1c930b84837fb4c2c570a7a511f9e7ef6f4b7f04d3ee7579c6d4218c531e88f12322e79b6e5f330b8e1316792cf214fe63c83d186452b0e4fc3cf2016114f24072661ce65948919ee120928fcbe103187ab671797d72f2fc36094ab559ac9d38217dc72b60e862741b04e}
\pessHexLine{e779cc8340ac3769a670034b54be1ec5cbf05922945b662899f7e922c5e584274a86974994ce51ce0b9145799703dfe433a1becec45a28b1e56eff73a656b1988557e95244e1e50fb9d8865f8924bc4915538d5db72c52b8ed3acdd6d7f93a084e869f04bf012b0a48be46c62202642483e07625242cd22827108dba2008e121df11555c9dede1fba3ea8d85fa1dca21bf0f35689223ff34098284adb9448b70}
\pessHexLine{4f595c4df1d47a932b36435ec5e693e11046a574e33445cb2610396e902e00ffe6568d39530cd47ec307a004fead52c06db83d89328e98dc898cd31132f74c242cdbc38c492187319bf1d89011c932049458aa2c8f548e074a85e0cd97c4e1146e91c78fd073077065acc95d119d4bb74a9bfb70b7e2190f0048976f490014473191d00e454023e6ce079d22160b0281c5432d236819b568005a915340739742}
\pessHexLine{df89b95a593e2feb88659ccdd35c95ca2b4b69c91512d26a0dcff5f63a897c83b092d4194618c2ae55436417b1d86ce8ff7c87be15ef0b652c65faee91a67f2de9db152f6dea2463cb8c73899aa955050aa37c45e029ff014ef1bf006ffffe17d8592603bd02a55542430276fd70cbe2107d51910d7b6484d17c8edac810e93ec324b1d388ea7d70a631d9b5c9aa55f2052d302089ab0839f989b015dd2c4d0d}
\pessHexLine{3007e5af8bdfd3fb777d14cc979c56491ded0a2d3afb91567a70106c59267490557df94d075ffed10464e1194c4729f9d4c5f58b5b4c1859a17525a168f5e77c015192aa978a6f3093630c64690c8a65c603bd207392f4a1e7b0e93b473a3d4394c402ecf9509b8ad04f2ca9d0a0053cc634bf3b28f06dba58a4b1e820b3323b2b628f1cfff10314d0e66d536264b5f8f4d3826c37bdbe72dee7a5404a262a5d}
\pessHexLine{2e6374515403d2bba4116b5ab798afd74c4713519e4a1e2fa047a7bbaa42214962d2a1b0f4d14fdc3aee3fc332817bb33b78f5f66fff7027287cfd4303fdc10f8eddc49eaa85ead43abd9676e0d3c313554828effb986c6c7b2075a87ae990c15c4825924895a15ac3265d4ce9d31449f6acbdd39969360ea0a501eaad124ad2d67e3a4edffef4cfe2a85e69c1b5f8aec1ad589ff0ad7c6e62ec7fd64057090c}
\pessHexLine{9c380f821b014055509d4183be035e6700dff12c500e695724eeb44bafb873f562032679acb83efe2e5b4c899525f70e8943836ab536245c16aad122785d0df1f6efe0f5eb6abee917a8cff6d3083b4d092b47ebb4ba15f7fcf2b3c6d6711d203a1c919bc67ca18a73836a240e8a0f132d91615211ea8bcfcf215bc4471898a6b94a48625b08afcab5d276870324d95722e96e95620ad2ee8c3643a67420b018}
\pessHexLine{d642a86242f422b34b07520dfc0f1650c7ac7f28b8f2044bc0bcd0a6bbe1ab700f5a534a1d005472d276da1acb55aeaeb1364bb14fa9059b04862d692ddcbc42e7459c01febdeb9e1f7f7e453d48f85830f6ee2b9cfd23112a4b4b1d3c5f0695276b7be0ca83912bbb876e1b976af4cab6f0953597f8978470dd2dfc28bec7393e5c917ca0471d0f738fdafb3950cd5aef17feced837dc0cabb59e8fc5a96d04}
\pessHexLine{e92280c5f84d8fba45ef674ed1705cf6b699a5f5e605da3f2be7da636d60ccf6e455a760cebcfde9af15c37887caa1c4f13167cb91d88cb167ba91a3ffbb79f40c167982b89e9d975da6e5bbeb17a3a5b7cb7c0ce57ebdf65acbf24cdf1b1cadb1b103275cb5ad4c603178d532f938e127904b6a2cfd26d697a932dc3d020f9f9ec7c89bdf0a4be8fba12bf357f53a00e7ba346311d5093498fedf73a41adb49}
\pessHexLine{ee05fa1f33fd1ebad17727d4072c69d8c7dc118b3fdb44521d7f6962aafa9e972c76d3e2e45127e2c9566469b2a62b9c53b02286cf12c5334c62e6e2c379d4ef138131b2b7b765e14dc1c0e97f56f895e3e00a47af7a7316ee0a4feb8791a167cf3a198846295ae149ce61d96613efa756f7e99f8cafb6989a927a8db7e537d524e81a4eaba18998dcae3f501e5966a36c89633f3ab7091b73d1d37b0aaf6be6}
\pessHexLine{c58c766e752d29fe81472acd4212ae7753a213aad45eb8a1b72d71e4e15911cda1be643157883a8634dfbec9d0ba9b305155191afa7a6b9b235d34fda8f0219bcd62dc56b893e74bb2d63c7afed4a9f3b73525525e3f561415afc8fcfb7c90b4aa8ae6d73e94bc936b3aea07bad9feffb5c77669cebd0a5b535b6ba5d3f3a072e146503f671b774d073e493d090fa01cc1ca96bf396f4f3e1cfb495b78ba76f1}
\pessHexLine{408462d388e565d812a8c18140b50d533356bbce0b366ad9cc6fad8ab02d5a2b1bb82bd6bacd8f6e4bd0a337fe0f4b0316b39a1e55613d410bab134808c06af6a034d1a541fe9833dea5cd7f78205b5bb4c5f2c80f668f935daa8c89e558515079ac54f3d812da2cf47596eae727a6c74dba8ccf590cdf81f3e34ad3d9b8942775fc4ef35ba11214f67fabcfd42f035e133dd3ea94e17c0447dd7435a03cd477}
\pessHexLine{d5daac02cc8f4dd6439a2c6dae6a9b5a039040ea684057960fdbd054e642af4601ae5bf163f9fdaf2abfda9b1abdd4415b16a2341dece0c3e09d88a8e593583aebc3bda45f8d783ea5efa9ccedc3435f058b53deb35579cb663a80da83f554247fa41f7d6cb97d8aaa8d9b8d37c241db63b87bb09ad4de7d6959d26d98dfc0d28f2cd67953675a4697a24b5e7307db55753a6275d7073dedbdbf7be536ef21a9}
\pessHexLine{1b28fa68050443f89ea552ba7b0124e5278ddfdde8da22c97b05a5a3783114c99667b2f5a9c77b2581c72f2875d00f3de71c7fe77984a71db247db838069b9566ccb8ba527350acd475d7a8af19a6c63ed23b7c54eb2de3537ad2c95b4faa3e121099f4cbc7b9d32cc1d3e0df5dade118f7cae3b8fab6bf7f88fffce50bd8187772e688f59a81a2f5a1d727a5136babf5078ae697c883da90f224df7a9cd29a5}
\pessHexLine{237573a391e747ac3f2958cf9ef8b81c653d7e47d6638ff54cb36e7d84b101396ace645f7c7eee3db3adc67589cb1df639658461321e10ae03d270504600ba2e4fe6951f4be1df66d1ffad222dfe0a504b03041400000008000000210045338dc59e0800001734000048000000757073747265616d2f5175616e74756d416c672f436f6d706f6e656e74732f456e636f6465642f42697447617465732f42696e}
\pessHexLine{6172794c6162656c456e636f64696e672e6c65616eed5b4b8fdb4612bef35754e08b8848b4ad430e934cb033dec9c2c0c0c8c38003186399229ba306f8d090d4488291538005f6965b8eb9ee02b9e79efc13ff92adaa6e924d8a94a899b1e435760e09d5acaeaec757d555cdf6e391f52c99af53793dcb61e0d9307e32fe02be5bf8e252b87307cec210f86506a9c8447a2b7cc7fa5e84c2cd840f8bd817299c}
\pessHexLine{cd5d6f2660ec3c81507a22ce04b819f822f35239452a19438eef03190ab87cfeece2c50f178e75b6c867499a9d946bc14be146d6e8b1654589bf088565c9689ea43912b871be88cec26be7792cf362d845c98c57cf121c8e459c67ce45ec253eca792ef37fb8b9c89c733793de1de6bd4a52dff931492debf1e833eb119ccbd84dd7a3d09d8a10a61279c53e2c9108044d95f17566592f67328320f1166420a5}
\pessHexLine{0a48b2de48ac48001c9daee1ed56110a09de3a6c904c78b94c62cb8add4864686d616880a309ce8ae68bdc9de25a2dc44aee4b12fb420b4a2a8de025ba25c35f38ed3c49d0a931ab95e549aac424bf792e2e203d372c690a6d1d40e97c11c0145fa0cc700295023c08cb99488505b094a980935378ffdbbf9f0c89b32f3ce98bf7bffd075f5e8b9cde491f9f8350cee947b04059e0f46bf86caa2826e286c6a7}
\pessHexLine{6bfc0988a93c4d60cacf1e623143e2afbefc5ab3c56196514c0a76fda6919fe1d1a34770b172bd1c1dbd4e16399b24245867a42f1bee5c0f21437fe1295b9161681ad2334c52712db31ce343b311370b79ebe22c4f38000c13995964e1cc0d042c5d34770204120c20e42b6fa5bf40ab93e9085129a4ee1214f8d8af99b22e885b91ae2d9472c4da22df2c97887217b110214ca4a76695ee4a820b92859478f7}
\pessHexLine{773777d16f2fd773f113bc8bf1f1859bff04032df40930c1fb7ffd0cdf601c0fc6f00662db66030e9453f9456cd79d3fd06b68e5ed0d20d0ff2bd793b757e4ed62dd95eda0ad1c8c819cd9bd42f233df474b640e6afa1c13cf8a79305d0337cc493172b27514d5a71325f16449aaf5ec6e98adf8390dc21db8527419261a78adf5bf6ae085dc482e275722e2d039f9ba8c27740ca1e86dfc7674b320d44d3171}
\pessHexLine{6523c3e5a50b03193fd7d3d93eda71f686535824d331c64c2638450a0310037e7252118430305d6e2b97b13a94183f983eccbc52c88495a3de3554884b70d11a8481ba71e22aaebf4d312163649712d28c54b83e616026c2b948ab2027d0b00a4c25635c4452fa0ed22462a54311e4e015d95b91ced50a9b39925e5ce204e6fa8e9ee07bde758be01b30bb93b66c0d44ae832ed593dac898611d03c4d4594a3f}
\pessHexLine{9f156060a792344a7ee6672b128506ccd1c480026b5800dc9bb9f1b580621cbe3218c3e78a89fac5e44924ae5d4aeefd0ca974dac792ace9814d6928b98f2d6b86ea326c2b517f2bffed35659d2b248f22b706b509f169b191b2c02e3bf5b1d1c65eb009b9410dfc95a9aa0c0ea795d66c38cab62d6a957e3f825e2dfe1fd4b1d8a159bb732b35957ac5b636d995290eebbad69d77bb43b5de3c1f4cb3a1fa3b}
\pessHexLine{76f2724ff5d536da463dac01fccad281d06ac7ad79e2c058e9b6643782eaa67c30e3950b1ad62bea94623bbccf8657cf43135d571dc005d3661712aaf92b1ce5d5fffab548edda2b9be95b95788d12547b60ef80400aa7c593344cb5efca795a7a2d5dc2ebd624404e52fb44957454753d8868b619b554389dd6e05749ce748576ced3a1262b47c67687ca7d42b8549458d86d8a6a154be9277a9d09c9453a16}
\pessHexLine{ed13cf20c0d0a43eb8ec5f3f347692632233d515c641a0d99a61766273dc8dcd5a06392a3877a3b14db34e30f2b21d681c2b347e83cddf9cfcebb276a30a78bc036003aebafa880fc282825ae61962344541919a0f6114b93a1edb01572524f1e27039625dc02bf02cfd923b4483c2acae37e84ce71740bf2b643abbfa52428d227eae7252dbbced154db5e61d6505c36c35a1ec32c4dcf93c5c93a11cb1cacb}
\pessHexLine{dfd8033be26692042540c58d551c3848ea79d71375923593af54df01727be3f0e71fc6a43059ea19cdee02c942a14ebf366a1a7d942787cc409de2d1dfccbd1538c4103c2d95ef08b2a67188e96e9756003ead39775ae60425c414f5eb2144b5f4de2bc442e357fdfdf9fb0314cb559e32eb395d486fab0fd49f2efc90aa1a53e55dc562566cb746fb59a9593b762be4a8a41bdc3d00ba4380d778f3e68d414c}
\pessHexLine{a9a2d59a7586bb2d6b3795312c41b155806195a4433007f265329927cba142d255cdf3bef06aae57c7c7689c87f53f662c08dc9071dc04825a1293c18429263208267162b85d6d5f0852d3f538aba020a414713e5f64337891e4e0e61cd09aa41efe4646d1d10f23d3d77cac5f1e4998e6923ed538f522b28416e69eba76bb30dc37c710c51d538c39ed81920daf7e975c437e7bffcf5fd88a43680bde2aac8a}
\pessHexLine{40ea0e9faa59b4372a29f8a4e27dc3874de8d97b6682ab7bd0d7728897c4d7293cb5da82593d0d616b9e2fa2a119b9aa00b0ea4172991ba9ea1ee5cb9ec596ad0f30c9b1b20a8d30a75246ff571c452e995d1add03390e9d85c290cf8a9a0033599ca4d1245e44766157db30ac6258b3ec3d8acafbe8df1d657b7ae02394ff7e9e6ac6695846661118f5b035df6bff5e6df47bfce2d00d9f52f58807981f4fcb}
\pessHexLine{6760a533f0f76af9ba8f5effdff37d809eafad046aadb67a79f7903d5f57eb34a8f74e9f7cf9b5e35bc57dfbade35559b513cd4fbb2d3a7614deb919bac3c14bdf6f6b6d1f2b7b9ec33490d376e8b2bd83ab3570ff5ba72f7dd3c183b7630f7530f300f838c439cd417bbd3dabac83f57a7bcb75e85eaf4735f971377b4754e063e9f62e65904371cb99aef6a26dba6e40e449772b675efae3abb61ff6a25ac7}
\pessHexLine{cd87cd0ba0cd8fca1b5773775d6568b9b65bffcabf71179784639ca92fbbf43177d76d5b95169b3748ead23069cf0bb9498c8d157fee9da8195796b1973b261794f1aa2143f3eb6b8b5536be6017b81f6c7cc8ee81b3e68d863e4063241c0369a9796b616fa86dbd9ab0156be356ac31c40cc0ed83b5daa59003816dbc056c6af5fba24dc47efbbf01c117eaadf9cf4968f0bf504b0304140000000800000021}
\pessHexLine{0059f3728c9f090000f929000048000000757073747265616d2f5175616e74756d416c672f436f6d706f6e656e74732f456e636f6465642f42697447617465732f436f6e74726f6c6c65642f426f72726f7765642e6c65616eed5a4b6f1cb911bef7afa82087cc24336dafb3c961121990652558406b67d70a1c40111a54376786319bec65b3254dbc06720abcd7fc81cd214092bfa55f922a3efaa179c892ed}
\pessHexLine{3536d0c56e358bc57a7cf560f53c982607ba5a19b1585a18e56378f4f0d1afe1aba6e0479c5529ec4b096eb106c36b6ece7991265f73c959cd0b6854c10dec572c5f7278943e042972ae6a0eac8682d7b91167482514585c9f0bc9e1e88b83c3672f0ed364bfb14b6dea597b161c735626d3074952eaa2913c494459696381a1085f354cd9a6dc978bf440e36bc595add34395eb02057a22ecef99e575fa5418}
\pessHexLine{bb420a658d9649f260fa93e4a770a097dc203de4fe3d34b5500be097a2b6f4b0c0ad53a97326e14c1ba32f50e40b81da26c9be0254b5c4cdccaca0d68dc939aa535bd3e45668d44b37a87a0dcc42a96b8b7a1acefdee149e2b609033630437899e1311d9cda225ce03d1045015f708a206ddd85a141cb92069ff18a6d08ae80256a0ba49d0238563b4aae758a3189e4ddd54951424923913d690dc0559052eb4}
\pessHexLine{79e51939575a6d90151ee20fe4c04b61adf35677ee199ae5550a4fc57cee4db86e821a4ab64a2c99788e2c8309f1ccb8a5b57350f842a0e31be756b4b95b61a4612ea464a04d62f8378d30f4beb58dd570c6116d0d81ee6ce5e4cd1107925b1e65aa8c5e1856a60e428a95bc4658f23e72025c102d29c1e545c573a4d48a3835969d213c6bee944a927366847bf3fa29b30c6670bcaaf81b78cd8907c9368327}
\pessHexLine{42a1758fd8199787f12d11bf4992ca88733c0163600e24f34b521db7c463a16573f5f77fc0efd09c1ca30fff6f17d20b51d8e53801f816d24b40fc2d9064ef31bcf68f29d9e58d5fce956e3d13083347eadf39d209acefb37a3ed752201c0d418823ae8a8e411698b8d5c0c3d36c62d8aa8ce152b24ee90cf15fc088626c93fe637c39ea2c4464e3d46db9faee5ff04b98eda1bb51da1cd38d5f76f871f25f92}
\pessHexLine{783526093869399cba1567105ce4972cb7c1bc8e6b2679662f748a7181c01d21920a9e6300783b477b6cdd49c13d742e3b6742124ebcfca3986266d081ada7ec2e3ba008b00b0a648b2050a3c439fc99a2909b36ad3947ac19f3ba63860267887e5e56981d4639c37011f834835f39e3af2311de5fbfd13583457edef1cfa234d1ed0c73d92a6a5d534e6925cef43cf38eb1ee7fa45e324cab3acf9b4a609ae8}
\pessHexLine{cce5c8bcb1d08d37d82bb009e1844cae4199a890c85cc0499f3db96442075acc13fed55c2882a32ef982512d9ac291cbd58384d8cbf9dca7f7d62694aba9f67951a6ceb4bae208dd028b0b66390260ac582f9d321fdd89b00e4cb4517293634ba17e769da4c35e2bf560d375e4f635cd5a563f14700776de28309efdcf21b6aedefedbed7db7dd6fbf832116db287080aca8fdc272dac19a8c9a95bcdc6dfb4d}
\pessHexLine{6177a3e9c1e555acc60ac3efa42ffde45a0699b4d2f03273113a78e3c3027b0574992a26bd1ce7967d504e00f375a6cd69e8cc82aa3e669e344216ae13c08cdc608fe6ba996994b792d83ccc8d2ea9d58a1dc19c950205c796ab5aae6ae13a3b41cd171ed7850ec62a378ac9d02efe81388d906edf6ec63995ea4de0f116761b33e7f7193af36f50e95a502f31894ce38bb147c75ef72240f40620df0462cf65}
\pessHexLine{3b904735af9861d4e3cdc81e4f45fd172d7a7db1f37dc0bbeba4fb96894417d4e921494468c887aebb24c03a554737039ec40d7fb782e0fe56c6c0b3bfe68221844397007061b425376c3e387de4d8f45a8adffee671007cd7494cfa269a40e75e442bcf106a65846b7b5ea7d1cb680d2f31158b8ec1a97be73b8c5b4afe595aafcad207c6c1526bba69619508ed7ceffa42e74753622460670e1c2f691bfaf7}
\pessHexLine{5de150ffa8e321b61c643a6abe8fb0ecc2683d30c6a489272539897c1273f25bf0bb49d7ed2143ab9efbb6b0f10de6c9e9c437d527be4ff5313473fe9b74d0478a503736a5286fbc9e7937d7935eb4fbbfb1d9258ca3bab359600f9b9d7ef3092470cb03ed366f1446c5a56dab1475e6edf96e259e0f2781e6743cf6407ee9c12afdd50b5e715ed5c0cf39de5cb5110bbc65c9c1a514914877e1762dc2c621d9}
\pessHexLine{f70a9bd4ca02f6ff3f52fc4e407bb27ebabf23b03d50a8c62a5ebc70f673839648d6626074472079215a49c7b0175ec5e4295411dceedfb7b73f2524a1cccca5bff2d124c2e946d804b1ec82285f32b5e06db07d446ddcd15954224676604b45402c4fc34d00d3b4713dffc55263be97e44a3c55836296a6435e5bed2767352b7bf38eb6a709a3a53683c7e2832612ea1ee7b7c1f9d633fced86dc4366eda7f7}
\pessHexLine{27ab016e3e5404787c1cbaee006f7f53a12a1a96f91808853ea6c7c1b812c22c8f72e386195e9b1b0728c96acbab7ba8dc022aa3dafa0e9b467d31439215fdd1c318bc4302f4ecf76203d046754a5339bf8829417547060e6e854bec088380218152da190835d982660785c9aed21972d7716f587cf0ecf9f183e330370b1358442993e2af2eaf86c97b57dd297f87deb75a6207be15982d931f3f38255bd1c0}
\pessHexLine{9b3e75e0b147feaf354edab05c3a103f774f5f2237e939bce6ea5c18ad4a37008040997e41aec26e0afd8d22bff934cdc11f95a08f2307c2e48db0e9d7addba2d67be09fc6ad0c01dba380172769a08e4678ef381a87437a964b7acd6a88b2c7770fb05019224c89126f856a615e5046bda64e361842f553ef1d32445fa55eb1882129b95a6068e4ba51d425abd0f954d86f840ef84f0f286cddcd718e6ffa4b}
\pessHexLine{2194b74665607e5f306e1b26ef0de834983e5606af415ab2ca4fc442be3e20b78fd3ba29ef5001fc11ef52033ce4b0e9648db4b167cdb536683c27b850b96cc2587bde48e990368d95825f56c87278671b02cdb3cc028aeff1766bbcbd3fe0085a975fa27f452505917a58edc1c3de64fbc39cd3debce8cbdda6237b68df20d24713277c11dc20517757ec24db2cfc2fe073f8799f6c2bd318b06e4ce247efef}
\pessHexLine{16b7039364c8ca0fdab7505f17d36dd846bc41d8ee801d796242e525c3be6f1e32c63e90854bbcc09aa9d30dcb1897baa2a965a38ada650aaaa65d7298842ce286acb2fb75c69486f9fe2ac4ecae24e2f359e60eb8cf219fae66a1c6215e28147c2484a5ad452a38eff41d6640142f370d81dc4703cb70039e880b771e59863cb5fef120442c3987c29c9ac17ae27c45c1ddff33c0d2bf592bdea76d6a21cebd}
\pessHexLine{afc774ef0adfc06afe4d83f2087c0cb537debdf4195fd5ddd0c8fdb6c91551d7ee15bca2eb5788bc1d772f1fc4f797af4f1276dbef455dd579effb51cacf114107bab6edef6d5aee6b51da2bb03f94704c36f47c48523e25d82683af0dee33ca6763878b9d49a5276fd6aaec7eca3181e1dada89f4f5da85a39f575c7dff9f1de5e5d65afa12fa21395e7dffdf24e1aa70ffdcf4c3b7ff01504b030414000000}
\pessHexLine{0800000021007269fde31e070000701e000047000000757073747265616d2f5175616e74756d416c672f436f6d706f6e656e74732f456e636f6465642f42697447617465732f436f6e74726f6c6c65642f50726f647563742e6c65616eed59cd6e1c4510becf5314e2b24b7627c1020e4b1cc93601457212e21805298a56edd9dedd4633dd43778fed258ac409852b178eb920014fc01ddec44f425575cf8fd7}
\pessHexLine{ebb589e31c482eb6a7a7abfaab9fafaa7a7c7398ec987261d56ceea197f561e3d6c667f0a89ac85d29ca14b6f21cf8a5032b9db4877292267b3297c2c909547a222d6c95229b4bd8486f41ae32a99d04e160225d66d501ee521a3cbe9faa5cc2eebd9dbb0f1edf4d93adcacf8d75a3e62cd897a248863793a430932a9749a28ad2580f02213caa84f655b195cfd21d83cb5a6aefd2bb3a331304b4adfc57c24b}
\pessHexLine{87efb4b726cf69cd586b8ee4e435b43caa0e94ffdaaa42797588386e0e3f483e8407829e200b47809982c087a2cca5477badf2f3427a95c191b16cb280d2a2219947c7cd94f3d226c9febc55702073a3670ebc61efe472ead145329f80d0135e72a6b2990c0a45861130c1911c8f84f7a6409087b9c9046a6493959e41e524edce17208ff1685a2a8d43738c76849cb58b42d610934c58ab30947434c6d91bfc}
\pessHexLine{41bb0a8439c50796d0f2d8d7a09476dea2246a4c81cc32884a6991275dd4855810169087d22ee048a1223c5d513271c2051b38e81ae1384c24d98d520c0d4626253b1f9732c39d4693df2b2f0e30a19c641049728831e095e7bbe4ca3d3e6004fb8b52be80e7ecde116c2344bbd815e87cd64d9ea1ed2f1280e7368aacdac4ea5e502e0c9913e57ce1143b5d798c9d6687a3638f4c9b146c9d8be9af2cc5b042}
\pessHexLine{893a2dd041d2a680c64fe4b45e4553a14760b7c94b23f812a5e9313d52133f87939f7e81d629fca68fd0017a0cbe23c4cfaba5f85514abd3224af556d89e12b4909f413268edc3885574145f4a1a469b28a7a6e81eebc8dd3584f4109d73bb6b2dba4df319e7e9dd0d8eeaa8ef38efe4d51f5dd58370e0c9ab3fc974993bb956f55ef4674737ef3fe5eaa52360d8413f8083459400980b2c1d0706ebe55a836f}
\pessHexLine{9c0adb68b3ddaadcae6fb49942ce041bc2f918aa4a71a0b49c702ec254140ac99f19e49dc3d492997212177c87a86d0a6706531197a8f6513ae6b228442721c74cdcb79995a4e1091d3a8293973f365e187440d46b948db8b17555f7e4d53a5a501729b93a3b7a1d5e37d82f018082cff953e9a9c19ed0aac13557e6fcfbefbf409425c615c1a5589cf944870d2fd4fea717d066b09657e4bb01d491787685e3}
\pessHexLine{6a2a0dd6932d1cd8c4ed59d2a47a9294561d627e42484ddeb38b8d6d3c51ee3ba3348d2eb1ad8ece6422f46694daf88644a057779218af3a529424b471c03ff1f125ffe1d20267935e8332eac4e48d74c406f04583e23f14aa08b81f8eabc3ad68312c95347069f2b239f002d30fab4d68ae0318a3a3a63996001224b3d2421663449a62345a41798c3da78b70dcd831cecf85147b7c6c76a169e915d30f0b0d}
\pessHexLine{c3ccd2990770087418eb239c88401b9c1a8eda524359deb4bca86caf8ee63b59623281438ff20bd4f1299cfcfcdbb9eda0bf2ec783ae8bf27cf9c5a5ea596cd8f1ec271855aa846bcb5a7fb9f4850eb2a2fe3551687cd987da2341c96b30aae38c95e4edc7f89cae20b573592e76d66d83516806762b34de735ce017de84e2584b3a230bb0a1579287e8f02a1069c8b37086d3b9cc4598989b2ebbcc81315e14}
\pessHexLine{caf744b85e22f49ce79acba33ffcf36b98eeeb4640110882670ad4a532b849e0a5948270ea663d46f263faf18066e1b8339d490f719da7df164c3029bcdbe0f1b57ee837cdc31ec1d365cc83d3cce5fc1a346adb7e40ed369b0b3dc3496f1da016f66a68fd0eb63e46794c7a055d8f56a9bcfdf91d6a64ed1c8b7d4154b91f161855be2acdac28707ce6db68ec6799994b2b0365279c42d8594416324ee92caf}
\pessHexLine{f8ca56a2945c47352b45ae7e4064efe97635bae562612abacaf19793ddf0d43b57216a3456643953f421ff759fc21db43d97fa5059a30b8af008e2cef49ef6d262e5f55c415f5caee1f1ae6fb4f2d8427694cd2ae5d3bd36ea11f62684bffa976b88357f637286c2105445b0cd45ed0d5710e456eb9b1ac6b4d27565b9f3068b4a6cfb35479830a870661f53833a6d2f937c85b5a1995dad68762d6eaa44fc92}
\pessHexLine{92359ffbba1fe068fc0c5fc08487c2e0c314db7077424576485b7fc9a273d65509bc50cffc7c1c2eefef2bc5f54ea8c935b0260d1124e891339fc047f16e175fd50db4fb996673a9719ece83fffdfc1b6ef6225eedcf4e157ce98c3ec1439e21e3a8e9b27b025177ea36ed641e3ed2d2193817a3dddfd267ef9d070ff7c3b07c5ce22f07526473d837d3a9c915dd844d606e5c71eb581aeea758a12aeddf37f4}
\pessHexLine{b743d337cd534ca3a6731edfc7295095b9a28dfdd455055a7c0bbdf37bddf7aef3f44c1bbf0a4087542b00be25703ed06105be76ee6871ae36e506d7c0ceb673959e2a8d915e676ae312fbde81e2c8eee07fa1a13350cf182ffcddcf6b9d117713525994e8cf0087555c545ec345b42ac6a7d26c2cbf1f9b6938cae14354cc385a91e5885f4e6a4502ac13aceb7d08799248aafaf8e3a2ffdefd0b504b030414}
\pessHexLine{000000080000002100ac020aa590060000a918000045000000757073747265616d2f5175616e74756d416c672f436f6d706f6e656e74732f456e636f6465642f42697447617465732f436f6e74726f6c6c65642f536d616c6c2e6c65616ecd58cd6e1b3710beef534cd18b84ca9bc4871ed4daa8e33a4500256962170d10180277979288ee921b922b5b717d2dda6b2f3da687026d9fa36fe227e90cc95dad64}
\pessHexLine{fd3889ebe62268c9e1c7f9fb8643dedb890e5539d3623cb1d049bbb07b7ff773785e657cc05919c3419e839b34a0b9e17acab3387ac173ce0ccfa09219d77050b274c26137be0fb948b9341c98818c9b548b04a584048bf3239173183c3e3c7a7a7c144707959d286dfacd5e70c25911eddc8ba2426555cea34814a5d21618aaf0bc62d256c5413e8e0f150e4b2ead898f64aa3254e8a1b0df30cb4dfcbc4a84}
\pessHexLine{fd568b42583145847b3b9f449fc253465f902a69b5ca418d00a576c6b802f535689992c02c14ca58b0670a2cd3636ee14ca0c5517420e125243c550527490e874f9f9d00931930ffb73d77a24623958b184e269a73c8105ec8d446611c10b92a4877489994caa2536ced1fa32a9da29a4c6bc13541e0187a3a4588b1d3264a78aee4d88055b8b9e125d364043f77db8c118ce759cfe9c6a75ccf4021ae266b41}
\pessHexLine{50fc2c1392e2474e960c75c6c0f1b66f8343d19f3139f4b8e4294a2a1c2dcacab224278d501f25a368cab4702317033eb2f0c265501f4e6625bf848b9cc6faf05048a66703868a3b6cd292c42f23800b1d96ac1272709751546a317581e245c140aaa125c70e5d6ca0630a4a8ebecfd0f84c64760257bffc01bb5dc407e8304820c5f9b95d5eb48b53098eb3988070c9ef90b8bff5ba747132f593d0496822b9}
\pessHexLine{3ed187472cc7bcefef4132438c09c3849b30faf630b13003db4c244e70c5444a13e98a8996baf194e52d95dd27ae1a55120c0615f6f601a53b8f848cf9b97563dd394e7a1d275d8f93aec36939e20638c90a1ce4cc9811457780284dc5811854728decb558367c701d4d7d9d61729eea945f3b2edf6b5ec780699df151fd7dec96776ad62f2401adee6e4a1fe8bb44a849e025e0eaa75fe7439d15691b975a65}
\pessHexLine{0e3de419a2fc08f1795d52f6f61d2c409c12f9d74210456a3dc3dec18e6e0080f58b1d759656fbfd5b8bdb828e4d43c987adadddd87584468dd8cc8ac25be74c09c52b48d5a5296b596c4309bc3ba3bd4eff9bc7ea7abee4b15b0ec032dcf71ecaaf6ce21012b18e81af8b582590e0c84d64a82b5f31cf45019da52aeb59b2b8a45b13d729932fb0d500470663ad06830ecef9ceebca9d40d2585db9c3c351f5}
\pessHexLine{ab57060ff8d350d9dba41d9e3fa9722b4a6c26849d6da2b0afd61b68dc71e5a3bf44e49adeabf7f185a3de746e5717f6e07e53e1536c808caf4e67c24e9c7fcfc9937a94bb0f478bd6f77adff37396daf78cc011b65e75a6bd748e9f3729dbdc4c1ade91a7d76eb5c9d98be1f1f81faff75d2f380f40d3096e8e41d0eb8ec2b069b74d91b816be8f31180fb1db854433899711e3db146c7f850ea00933d80433}
\pessHexLine{57807a4ed1d024b75a09aa534d9b4c915b11316379f9be6d850fdf9a10758cf513ae9ffee737df03d7a1db1aa6d829e631f6c2c1e021e3073d104d5f14bb03da8f9383a45bde5a1def02a75e367c74b7c479b9b5f152fee282e7427fe5be5f7eb1df9c5dc40d78d536af07a44dafe55ad7641cd360b30c604b23d1836de77daf51f3749ea75b3b999b1a1804b9a45b12c979e496d8eebbfb2150e7f88efdd3ab}
\pessHexLine{cd38fd0f093c10966b96b72fea742fa63b3a94e1f5018babf677810c99faba7298d86ab02c13c46c5c7ea6f40fc4e435041e20dc2d91d8105949bbce1297b79199b6f70b1d4c5cb07213c111ef7d78ddece275dd4c6e2133df9c05e93197140cf1866e5b7ef786f452e4146b9fb0f52e81424a86128181c1a66fd2e2cd84c9316fd94e12db4d9ff7b8ef5202e9d41a86a5fa6c915643cf2a31395d60f43a1a2f}
\pessHexLine{9be972951e67527f6dcd28e3281bc95b8863dd946cf2d11f39e1c471f42827b8e1a6f46cb03e2845cbc9cc88946ee3e01ec6066ca62af43b2d0fe29fb51753da2acdd2dc25f633f7ef09ee19ee5f175c4e855692deaf703e48c68f25b2b6a45393ccbcbc113b3c0bbe9302abecec50e8b442babe688ccebda2989ab509dd1b5fb7ebdbd058b3c2edde78a136eda69ceb42cbe01ad9bd6a782eeecf69d8e4e887}
\pessHexLine{d291f8886075fc5d3220e058536dbf6eca70d1827969bb4e0eb3688e4be267f4de5263b6ee67f45ac8c32bcc486103b570c9c081e676b1367fbdf4c795c037cbca5b4a9e189b4b690f1596b8946179d86b72c423e45c8ec9dc9fffbcdda4c57d595e51c772440a7ccd4b57b45be93ba4d47d4005724193fa20a06ad95265d8d831243b7ab038776daf6125a971a0e9803c44a5a9d2fada77f5f62fbc06f4e82e}
\pessHexLine{70f5f6ef28e232733fdb9ea1ff05504b0304140000000800000021001bb95a6e590e00001451000042000000757073747265616d2f5175616e74756d416c672f436f6d706f6e656e74732f456e636f6465642f42697447617465732f44697274792f436f6e74726f6c2e6c65616eed5c4b6f1cc711becfafe820804346cbb1441b71428702285a300cc8726c31b001825834677a77c79e9d19cf83e4fa01e464}
\pessHexLine{28b7c0c8ddb925f905b9e7a7f097a41edd3d3dcf5dbe24da112448bb3dddd5d5555f555757d7ecdb3bde619aadf268be28c556b02d761feefe4e7c5a85ea9992992f0ee258d0c342e4aa50f9990a7def33152b59a8505449a8727190c960a1c4aeff50c451a092420959885015411e9d42af2811253c9f45b112cf3e3a7cfafcc553df3ba8ca459a177b762e71a4e4d2db79dbf3966958c5caf3a26596e6a590}
\pessHexLine{c0c2a7954cca6a7910cffdc3149a13959485ff3409d210187a12951fca5215fee7691efa9f24ea83282f57fe67aa48ab3c5085e7bdbdf32befd7e220282b1903934529823429f33416e751b910404fc8fc342a7399af70a1659a03e3e769fe958056cf3b48840cc3a88cd2040898b1c142267355882f44998ac3e79f1c099984fc011a8ed2d92c8d23906122d405cc1925734f378aaa8071289572912bb56328}
\pessHexLine{464951ca2450229dd153c91c9fca185b4311e2c27690251851947915204bbef808f43383c59a490b11e0809889d89545092c01e8d1c2ce645c29ef74c56ca4f339a827cba3248832f874fce1a3f726229399cafd525decedbef7fb9ddd3fbc73e27bde11f407195531ae0884b184fea51273508195ad9155bc12406196e64b5e6e0a608aa0dda38e2948e64c01638a352942594a66cc17cf15a806e045cc6ace}
\pessHexLine{a36f24d215499a0be9152a933937c8a2a896197d8c10aa5f5711689005a32e408c0230bb04d4a0186295cc41eb415a018a3c543ef10e5c0a0550b64c8262a1c92a9604dced64f44cd84de45215600fca85acc629c0d4479cbec854003dd304455795f214c45d28d2a4e79dc93ca2966f3f4059ec89a355a6be17df928450de7be2094c9baf9ec953153f35add8f97bcf03fd9de15242356364c19c05d8b586d7}
\pessHexLine{2cca41ea3017280808d57c09437e1b9ad18a6c8378479c83169427d012400fa1ba107bfb229af1671fb425f6c543d46e622d43c5e0045a5d1e7117e6813a30233d5c1f329967729556e500fba0c9b92a191dfd4b0196050c9ec1634dc13f075488cbbffe8349d1d76de852f475e179b88f2655f6f563462cadf3be3ec8a54b698633d63c74e6831e65b7873b13d329b09733b087a1d97997509b9de2bc874cdd}
\pessHexLine{496c9de33cb6a13bcb1ed169b85fa3bc1ab8fb0eca6a54b18fc6a73560fb140e5d811ed80b75a5c9a189d5bf4fff5b62d328f912ede98cc89eae88b9084982e9836079b72bc054e9c92c4aa68144874c4ffff8fe63a789fb625b01fbd11437a363cbe8493d25f3364dba53920db42662335a4f1597756b34895883cff3b2363e708f4b59eb80c65fc971001891ce1ef9220389adcb977f61ce26626b6b5cc3db}
\pessHexLine{bef530db3eda3613046de71560ecf287bf134961cdabdd475cbefca7867aef238df0ce33235dbba7a6397cfbef7fb4b04112c8334dce7bc9e54fffd28de2e1c43c178fea8fbb973ffd9b49e44c034614b00305a50a2704b309230bfa0d2b93da80064f6ac6375b9156b385e862c8b3230e603f2e555e872c31ecb1ce4688dbde04621134cf3a4a209b4a13d8ba71b3239d99f1852f6097433f8d7113d9b9f6d5}
\pessHexLine{3556463cb2d89a3344cc36d876d60b43640f779b0fa2e2cb14e467d182a381c8424fe176a1267ace94c2683603079394e3ee189e3ec34864abcb11c002482d65099b3db18d4b8696ef847f61769ffdc7e2d80f92b466513f300bf18bd57279c2a3a89f7677ba9b8e60402bfb8f35b88ffd52c78886647388a5fc8868d7df77f9bb25a96735d4fa364fd88666680bf5ec5b3dfbefdaedb7c59226255cd6bacc6a}
\pessHexLine{766b3d1966eae1a4a647faff5de7138f052781513f43fd2961df06a392c229027013d8138ef893d40de85bd16596ab655428c23abbc536daa745a9b29f2be47b1d352e882da163d98d55d26a2ccfcc969d78dbf855ad438800bbbe9aa24024e39310b991e341e6cb786372844dcb730d2f9fc5d4b69959f1594d6cf5b2f4d65b9a409b4d1de4cce2a8cbe8b65de6c8426d0f41535f6796fab3590a09a63b1f6e}
\pessHexLine{fdfcac330d3e32f2ba9a43c8cfc5711b1193be488f8d910ce3a42bf3db0a03ac3cef443dedd80171d18e19aea3310cc878473d6e0458271b6bb4cd99a3eb368346d7e4168fea2482bac86452a07f3b5714d492734cea836c2b30b05b7de8a8fe10cfcc7dde0cc2b31fc573599a0d728a26fac8d9f8a6f4a76e34309c3a7fe0e9bb866f37eac0740947371494b8790e9d5c9271ae64b8aa43383759425989316f}
\pessHexLine{ae13023fd71086bbdfc46ffb5a02c664ba2a9fdf816b7e452e89d7364d67d3184902ceb64e5722544114aa6d6382d6620eb22ce69c181e10f980c048229905b5706dfe0db37d9cc7b2b644b289d0b842955b4b421c7e7eadc059eb98163412b3e229e9c7fae0c5f13df172f9f2a5e0d168a8c3c8bcfaf81ab6f5e031b8e2f821fe090dc7271331e5bf14607320cb00dca3ececc42279c2509e3871a4c5c90606}
\pessHexLine{515b2b7f055ca0afdedeb61b83b6d4d66367ba070f74df5ee536a644d66bc2b32a1189ba2831dc2c98f1da40e981994f1ceb2e272e63bde3699ec1c135dbf5ee70be4863bb475056d6266c61600071b036078b6dea644ea34227907355ca2881ef46f5b5bbed13cce601f486c0ef38dfebe1df73747e051a77148aaf8714b373f378dccec90407837208cbb4cfe38e7395607e21fa064300ee6a7784248a3bf1}
\pessHexLine{b789e5c638694e6d42a82c8eca461c8b1e98f5827625a2457387e893ddc4ae732ab34c25e1a4ff64673685d3d5d404591aed7b83c9273d04533e307b54aaa9fa7a4a09c53af1132d264ec489334d810cee4c2e98684d46a3831e0aa8f5cde1d0ef7b7e629fb318bb2cebe4a8cbb3187ad4d77ca2b7517bea3e4df33c3d37d769743ba3efd7b4eb00a0a2696817e464aab23c9de772b9ce9510dd37aea4cf95d0}
\pessHexLine{7344ead6ad3b95fa7c652769ba8a2123b4164626edb9194e639c034651e87413fd6b9c03a2d73ded300ef96692f9ff4aa90c0e0af62690ee17ebbbc728c9aa721dc6822b046bff7f30737c621d9fdc21e2ba3ef82e4167b9b209d91ee83d1db864a68b7c3ca76262929ee1ee09f1aacaa333f071b33c5d32369751893b8cbd465f07c92b1c5a7fd188d447a31b83ac7d066679f94b99758fc3db7e512d0783a2}
\pessHexLine{560474b38805b5a5591b0e5af8396ed6ddf3acc0eb9dd81c62cdea63d89273f49288bb02f3e1d962554401553d446e6d09a0b07947d899fde263ac0501c30aa2723545c95c0d94bdd994cd32294dac0d1c4baf0aa59ba55200305a070db93064b052623c8bd24e9fdc729ae4f287bf99b88abcdec594ca60308e03fe6aef1df3dd0ff0fa690562d509954026694220317a02c985e502649ce63288d1bfec0b5f}
\pessHexLine{2d3358701d8bba13c2a69b9487291ce2ebc9ae71e9e4c4b9233762d7b976daf8e289975288adce7a877251e43ba6b4da8e9d4277932afb429cc27a97204cac4dc2faa3f7454ab550ba4390c2047016476783f68be68bdd36315604d51b7bedb5d7b6688cc936ec78934ce82bb6619ce38d19df3b33a6c241d7924df1271613a6753fd36cbae205c72696aca1f4c6987b8db9473ada9e07ac9d493f10ef8adff6}
\pessHexLine{0dbe8776af69be31fdfb61fa077df744713463514808aad784d92387bd9b86d8bfdc73df2d1cfc368ed8effea007acd8531e35000ba6c18273fd01ecc4293c90bac02f5abcd6bb27b6911726c275b05fe89d8f36cce27d34928168571f56a5475b2bbf7d8219e43ebbd3e7dbb589bd9b87c36f6ceb46d1b59367e931bffb6e7a7df8a9bb3b367773abbb9edd75b629ce541ed922536b5ce94cc8a12d6ccf0d6a}
\pessHexLine{0b4f1b6c3ba86d06b4d6ae1b153beb0cf276a2da3736793b41b2639cfdf6fbc0c213e366a7fb20e9fb6ed10300bc97468dedfa2318da5c76cea024b73285989b5ea5c3d267498d3b718a4168abea1fbef882cb423042a7424ce7c21636ed28547ca181447e53d87d76023392aa5450d19b370e038558ca95172cd2b4504edc6e5e8a14886ff60b1c1354007e57257f8a6552dbff408594799f68e84c6b5f16ea}
\pessHexLine{1beed93b256ba6c3e75e4d69a0a7b5c09ae6e73cefb0716bb599021b2d3a7e9752e679c477e5120e515f574abf1eea28d1f1d91988aa7e4903bf252ae4a08b5e915d2b46f632ec3a3b3ad063c76bb8f8bd0963801d45d2318a17fc0cb183cb72d6ab5f4649a800182d159012afea028ccecbb958c6ead11b995cb40ae8c5eb36aa199d5531e222a190128c82859913e0b04b689446b770a5a986f24ce019e541}
\pessHexLine{1595a3e57b4f56af40a4ba2ccea98643cd9a6ab80d2adeb0bb6f01422ae04f2dd4d7e77d33c0e2daed4e801e2d7c7bb2b27353d51be9fbc31664b5ad80b728ea824bfb0a87f316b1799d43523f2fed319409bf99ab6ff4f935677dd13fd3cd1643b5ab1b0d459eac5a556a634107199e0d3a06d57cad922f479834cd35cabab67a5c412fcdd19a2f5ee4ebaef922ec6f1c0b3c59fd3caabe6ac36c186dcb40d7}
\pessHexLine{d5774d5e6fd5d7501504051ece8ec5153c5ca9b336f90576d8ae75b8154b1c291ce8585ca73860bd415dad7280b91e8d81fb71cfa1e110f2872a051a8ebeb90cae22e875d8cd73e1269503a35a1d496adea68237d4f04002a23fff776d758db9a9dbcc003a5a1ccdb999b76a70ffa5ac5aa313ff0c89371fc5c186a93650f878b2ed35e97c202f754543df287575df50d39bbcea2b227ae1247fc40d923f1ee7}
\pessHexLine{6c47f1b41e466b5344af0949ebb3291b8269a354cb86b4ae9087b96ff01ccac43808d589918e244eba5911fce128fc09aa36f844fde34b658a274f5d889e48ca636c56840ea8cc15c6c4eb8fd85ee376d6bd9c1db992159fd0a78f815acc14be55c95994a7c9923387baa7ff5152aa3cc3b77150a5df5f0bf37f86f313046f87faf8fb995d587da5cc9fb6dd040acf54df13eb3e86b30d032d2469d7e5391932}
\pessHexLine{1d753fdee065de9b9c7a74fac22893eb6bd2649ebfc0a3606b49d3b108920f8fade9dcc5b55fd00d18a0610b796221373b1eafcbac7701ba3695fe4a51fa8bcedbdf894d39c51e37bd14b881ddad7b79ecb64caa69501bbd37d0303785bf3506ffacfb69b6ff01504b03041400000008000000210058755b660b0400001b0a000044000000757073747265616d2f5175616e74756d416c672f436f6d706f6e65}
\pessHexLine{6e74732f456e636f6465642f42697447617465732f44697274792f5072656469636174652e6c65616e9556db8edb36107de7574c5120b001599bba4093b875007bbb090a2cda5c8cf621080c5a1ad96c295225296f8c20409e8ae6b55fd06fdb2fe9f0225bdeb591f4455891a33367ce39e4fa62c42e75b33362bd71302886307e38fe0e5eb6255e236f7298490961d382418b668b65ce5ea1446eb184569568}
\pessHexLine{60d6f0628330ce1f8214052a8bc02d94680b235654251438daaf8444b8fee9f2eae7d757399bb56ea38d9dec7bc10279cd46178cd5ba6c253226ea461b079c28bc6cb9726d3d93ebfc52d3b242e56c7ea50a5d12a1b970cfb9439bcfb915056317a3afd8d7308342abdf5b5538a115e80a1a83a5287c21b456a835108c9fca69da805218b78395708c3dd3ada1b60e8de2ce17eebf1c11a4335a4afaa092a2b1}
\pessHexLine{507055a00c030aa253fbf22d972dfa8e9cadb431fa86aa6f84c11c161b61c1624dd3880244496308eaca9b460aa2e53471ae1b890e01e370605d60cc55c98427eeb136a84012acf1dd24376b7221312374178078e15a2e81acaaa90b373b58131039644939b620be4eafd764499c40f22053439085200620ee58f8e6f9378f326878832677f86e327ef478347ef2eddb3c78a6788d9672807dab923f73afa9d2}
\pessHexLine{5e9da6757c45e016832b8c6db91161e5fd8fdc7198c062d7e007781fa6f7d34d602e14b1bfe62b9457ddaa2ffee08d1ec133b22138d90d9c74f38247a5bc3735a7273dc84579b013365a9636079aa0c45e4002e6c079611d3138cc011daf210c0e2893c0076efffa07e65a4bda0ba6a5f561b73f993200d16b13bdf5fc88646896fb50a565943655c441672990e10370371af01dcddc83e341549b51a81d17ca}
\pessHexLine{0b855b24e73b4d0aad0db1a7dafdcc21f62f3a88cbde8919dc68f307e8d691696744a07900069530d6794bb52aff971694f32e8493e91df543f3809c0a0bbaa6ee97257a83aa55e9d84d9f7654e2fb8307012bf7568615cf3a800d52efc1d15ba03b1c0ea3e80b92b97f13c4227f19d67a1b9de0862e0de30f58e01cbbd271f52eb426dd7d2d5d62613bc007f5e960d6fcbcfe4bfcf3cb2d284555a1a1734e55}
\pessHexLine{61da90fedb4fffa68fc3fbf03356f5dcfccdf79dc0eddf1f23e12c5a1109f5423a8469da89af3d885f3ad6f74112a7cfc1449af7a924faa7b8a4adfb28a7d8743827e99c423a0e72583c7f7cfad61dc91e61a6e173f89238c7aff769eea77b98d0e85cac7684b8e1144adff915f2324d1b0ab3c321389a37a14cef9c91783e016861e9eb96ba5afa082de99e4d1cc37cfbdce57657d71d01bae8eb364875b77f}
\pessHexLine{e8799a407fb1676dda4f7c02170fdf97d79f67fa3962a350bf46fefd3cc10fdf3f4d2551bcaee6c8112a0a3d62a1c7efcaf6da1c175afa81026fce26203bf636a5dfc739fd193399a5201cd2de2533edeffdcc0e76589455d6e99c4559fca3033b2891f547ce0e63bd650ce927857f9cf997fd1f504b030414000000080000002100e4667dfd920800005922000042000000757073747265616d2f5175616e74}
\pessHexLine{756d416c672f436f6d706f6e656e74732f456e636f6465642f42697447617465732f46756c6c506c6163656d656e742e6c65616ed559cb6e1cb915ddd757dc208be902a4f2c08b2c1a5102599103038e13db4a3683410fbb8add6252552c93ac963b8680000318935d9045b6b34df203c93a9fa22fc9e5e5a31efd14dce3209220b58ae47d1cdec721ebc97972259bb512cb5b03933c85a75f3efd09bc6e0bfe}
\pessHexLine{92b32683cbb2041ad4a0b8e66ac58b2c79c34bce342fa0ad0baee0b261f92d87a7d997508a9cd79a03d350709d2b31c759a20683e30b517278f9e2eafad5dbeb2cb96ccdad547a1a75c10d675572fe24492a59b4254f12513552196068c2eb96d5a6ad2ecb657625f171cd6ba3b3eb3a97051af44c985f32c375f686b352fc911921eb9dab15cf9ea1f1d96f6b61985a5f0995b7c264bf2959ce2b148b528d12}
\pessHexLine{5c27c993f31f253f86ebf72c37b068cbf27ca158c5a10933412e80d5c0df0b6d44bd841a15af705cc9254e4c92cbde5451e06fb140b9c0575cad41cb56e51ce6c2c09d30b7802e01dab3e4061aa9857521831b848d5b27517c92a3e3a8612e4a61d6203468834e17c00cc22b11744dd6f9c5fa0c550003cd2b745ee430675ae8a4e1aa6a0d210439ab6b69608e8b985028890c696bc54b12dcdcaeb5c85909ac}
\pessHexLine{2870f335024c16915745e2fdb4965854bfd08040b538fd1b9a7069be811ced30aacdadbaa977dca32415feb01c43026369814212542b73e7515d00af30748a2e7aacf725371124da8b8ce2a5c64f1a6390f737dac70686064e90b55d8e7ecf519fe6644f92ac9812f4e4c35bb719374ef4146ed60dbfb701700e979de6002d5418ad770479d81ce0ef5a072a5b2a8e9b7c8780c27c4d7f33402b1d0e2d3e7d8e}
\pessHexLine{a114a30d263e10a6f04cd4188f2fd99c97d741ac332c4d00bf262698b76da6b33d45bbb8e2387fa964dbd8816970ebe1cfdf7a79384cd1806393d72d86a0f6e198dd89c2dca6d90bccebf7b4208c3bdd83f120654620580f1ebefb930bca332fdf3b97f919936814cd4a53b80882fd0c7a8e8243e83943a6f00a83fce1e35fed5f1cb5a0ce44fd7bbb912babf8795bd39ea261fea1436cd1d6183f4ec4730ca4}
\pessHexLine{be9770f1b3911a9a99ad5899061d36217099f36c97a0b35d62e0a703d88250ddaa2d96bf8d4f8f329d26e1b487efffbe43fbd9c0057afcf0fd3fbcb4c1765a776da8dbdc1e960b8a74c55981550b6b7cbf68e186d8b8f029bf51b930e24378c4b4713096366c9d3d67ce5517cecfece46c2e96d77521587dfdae15ab51d8e97555c1c4594662520f03c0a371b80808eed13e4c0ad2deb3be5f780639ddaf2c47}
\pessHexLine{64f73d7c3822b3ef3ba19392ad656b287afaa5c4eb72c2d29e114bdb1c71ba6d92bfc2342b51a52bbef6e9afe9937bde5bc4eb9550b226c9535fab352698e1aa51dcb510ac918d122b140b6c3e573c40f6d21b78e1eb87fb3fc386236bea2843648df4857b2ccdb97250da304a3a69515cc117d00bc38d7c7af8f8cf8db48895d4c8e75d2e5ed84873f8673b03ce8f6f8b3b948785eb0b2b68bea61014483724}
\pessHexLine{36c18571448bda388db0a629d703616250de383113ecb14b75a996d601aa3ab43eba5ef2aa62d1f983c527a8ebd0b289d2b7a193305652080c166db9074c7695ae14a62ee9278348895df0c2cf4e53d2e6704bb328bacbdbc9203862730c1d2508988c1d7212fb22c35ea845e97a3ea514b10edde21e084b495c9d9bcb62ed08970daabc6496368da949a460540629f648e084564f61c83cc16567c8c783b804}
\pessHexLine{04f74b39048edbd71107f6bcedb00d87e5938963e8fdffbd38b18838cc91ba23c3ac6ce919d0bdb80376aae3985694b9452ab1bca5b97e6f448dfc1239592019117d6d780313bf70eaab2ed1094fafd045cb3b22554a3bd2d40fff28d8f5212f70321a0ddc669c1d1a0f4d39b2db173512d1c09936156fd9db6cb0f4f0eec4a678380a0eee5027eba8da4bbd999aa707690bbdb3b42f24f131dd6124b3b36844}
\pessHexLine{2e77ec434c6f6454fcbdf1bd3b54d785a86feea493deafaef92dab97aeccf6a6f4d0782469d9864394063bab5444ead1466c7297beba23a17356d8d278075f3d7cfc4b888f01efa7c95f271bfd686cf264b0387afa485b4659e5ea84252931a57aad749c57877b069e73f1f49f9bab2897d0ed30c786a67123db1a03c6b2e3d1c6a5a74d18eb4b3f5ffedfeca76dd89d83726e181204a4542e0888499d1183a1}
\pessHexLine{b3cac5d8bc3e7f89848b426fc14a2d631006372b5ecd2844b2aaf10b1a251baeccda1faae9d2e4e16fff86de0ac465261733fcb85120fb822d86d033dcd67cdbcadc8d9143a03877c79570aed2b0906529ef60a164e52806ddda84ab96fe1d033530cfdf6c679e29badec2f6fee1244ce29e10f8b0bb31dec324aa1c2bf3776d5cc743a135a97f68707277b4b4b8dac7702c80c494acac74202c8c532f0f9203}
\pessHexLine{43a752eef3bf98fdc1a5c4805e877b05ac641ceb12dfc17c6624e99554155947b26c24f077c9a0707e32333a961bf53148f6e7e5499b66fa83283bc0983aad21eab2cd9ddd49b74e4f533e45e498838d01efc571741f7e3e733fb4f83ffff2b52cacd8c61fbbb8c6e95a540d035923adf9caca3f03678f03d15ae5e2fb6b68b5bd500e26ee51b085a23c8e05a75b7dd9d6b577e1e27da4ca7aa358ade95adf5e}
\pessHexLine{9763255fd9a359510983769f0ba2c7f126b67f44a022ebcf09f1527ea3be0eb3fd44c735274ba01081cab1f8e0efe9f062d71b36a594cf4635685b09e8467f875b265586961f6cdc7b73769cabdedeb4473e00f6aa3d916202a83be56ee90b3f1840c725f4ce941e2646076087e0ffdeaa0edd70e7f109edf0f35e136c6cf369e33c397504bb2b3ccaece453f7f79111f779f4c558eab5ad51173aa6ffec6b6f}
\pessHexLine{fb1dfd5cfa9ca3c9116d2cd9d72a9d98433e751790c47bed4d3b9e388677625215dc5e3cfa57a97c65671aec487ca3a5d1d88d1d3a654fdb539c3b8570e1fa59efc99e4bc79ea5300bdfbbd0706f92399efd5a7a61ec812878c3f12056e76bfbd1dc6e41c3afb8b6ca7e61e79cbed517ad62fe44f586fbd240fa6092bd736f268692d3f06a733fae1ba643d41491de33673ff69b0b67fd6d4058c7efb8f0917b}
\pessHexLine{befda5fb7f01504b0304140000000800000021006796a61961080000101c000048000000757073747265616d2f5175616e74756d416c672f436f6d706f6e656e74732f456e636f6465642f42697447617465732f46756c6c506c6163656d656e742f47617465732e6c65616ead59cd6e23c711becf535410c0e000dc91b1871c14cb8856508c059475ec95e1000b65d09ce9213b19f6cc76cf50a2655d0df866}
\pessHexLine{f805ec63f204befb51f424a9aaeef92367486557070964ffd4cf57f55557374f5e041745b9356ab9aa609684f0f2d3977f82afea545e495146709ee7c093168cb4d26c641a055fcb5c0a2b53a8752a0d9c9722594978197d0ab94aa4b612848554dac4a805ae521a2a9ccf542ee1eaf5c5e59bb79751705e57abc2d8d356175c4bb10e5e9c04c1ba48eb5c06815a9785a940a0095fd54257f5fa3c5f4617050e}
\pessHexLine{6ba92b1b5deaa448d1a057aafa4254d2467fadf3fcefb948e41ae73f603ffd7f5bca24084e5efc21f823b02c74aa9246200e72238d550b7463890b71dc222c850601090acd258e6546acd1f44b4404ac5ca35695c04255a02c5446684b262126222ff49261b1b80132341c6e95915036e61386381f94a658a2d008ae578a825009a52d080df2ae44b851f43f4e2ede7c797d725d6459912b360bb2c2408e461a}
\pessHexLine{d0a2521b8916eaca14799017b7d228bd9c63586c25450a45062b952a6f0e8d9a3aa954815a1672a5341adbb9524ab3ae2b41d311074ba3f9b624987a187b6011d79d9004bad084158a2018ad644541b01146f1c8fddba23628ec5a98a5ace014aeb7a57c807beb864fe195d2c26cafc442e6ac85ec767b1e0280fbaad937b6ce097de8b4cd3ab44f61602978854e5e186018d486829eca0cd6a22c65fa2d856b}
\pessHexLine{86f8c83bda8d59eef644b72aad56a11f7302dc189c9ea18d8fbffca7551b95abad5589c85fb31816166d443eeff220a2b4886f5585a1700b1e7ff96f674f2ed76bd1b32856fa5f84ea46b24b9a018e5eb7839ddc9e17a767b0d8a2698a7204456695233d27278ecb3b9154bb26758a66985c4b736e96e43199cffbc25d239106ec668c448a71558de1f6b8c01b513d0cc16c5044f5003332f33c4db106d9a891}
\pessHexLine{e3d00859e199c70e45f3f7c623730befc6f6c60cb237970cbac1c5c55a2ec5016889c7b39c52cadb387b09ff1c463d3c9811ce970ec785b0c86996c86e4458842a640daf9bf67b361a44878687c34b60d17dc9c7916c905b898d2f4e38d2063853fafab6b87c5fabcd9e2371595845e9e6d47aa128ca6225165828f32dbc73bc7c45eb51fdf252a74a689617dbed7aedf2620e3c12a173f9d68df3c739bbb59f}
\pessHexLine{47f35e946ea0b644764edde95866b92a61c625772c5447c3ec62b91bca01baa4822067252ec86d60c6d68d879576875349d3468be181d934ba834214468469d432180564b59677955f458a890f0b3a6ca8607128e760b21c8b0f29dda905b6364d3118487066f59266a093f2e239d282b89bac845eca7d9c8e45648c7787f8d55698b3fdc2f41181fc50337c897bfce1a7515a8c49a03246882db671825d9cf5}
\pessHexLine{2477a0f83a8ad3bfff06b65e602bd10c8c16d3d8fb1c5b996773383c7bc81a5477487c91c5da95a3f90883f657ce309f41beaf29509f3b0f47e1ec9d62bc3a0c1bf9d3c66273f802bb3109051e9298b7f9a0d34396505725b06f22934a6af61044ec14b193c3f6d91384e18e005b28ea285819a70e9d31a7d03550beee84c3c146c64a32cd6efd213e9a302891498aeb688fada81e52ddc0711ae8e1b234455d}
\pessHexLine{72f1a44554bab94cb65bf657722161ab2357512785854e7f2cdff74cd8b6794519bc7b9e4876d82d9fce9e79e3098aa64c72bbe2a1e54fd2b4cfbb0f7033bc69354d1c626c6fcfca09d7786a2f19fbf6deec9e6f4d1ac55c949106f799324861ecb30bccc791bc7a70552c555986a9c47d306fe18c81c71f7ff57b2357bdf63a9836717957d86d1b5be344f945dc0b134b999c48d2ce86634cf5dd25d110afa2}
\pessHexLine{454200d0dd059b5422bc6fdd119ab5e2f5d43c1775e5ce080a15b1d1df8bf826f76fac71432e7ec17903cd85b091f9f8c3cfdd9823217af13d44777cc9432fa2bb51d77136742b135d54cd6d8c37757e9f7deec3ed168dc9f11bc3434af6b2782f2d5a95dea6ca5f1d07d9e26cb395c23b849bf1973237efbf74363742a6b3e350527cac43cecef0e0aa9e134f13dbf734ecea3eaf4b7b09b6727775778def5f}
\pessHexLine{f3dd112ff8124637ee24aff9268af732ee57f08c50324f2d275f8fc39463315ecfb1d22c4733111df5b5cddf6aa7b8c9894c32b0e723796e57bf94f330ade82f684aa6eb10d8066211a74b9bebd80ef2c05352baeb36648e3496548dfc9623a7101a5b99ba29ced49650dbf8aef56ede62c30eccd99cb7fca909e81cdc4ca3fbe6b9857d0fcf41a1118cda34c5c8bac27c04ac4f3e692af6e185ff3facdec367}
\pessHexLine{43f689f29875fc9ee62bb6dc5062196cb9f821acaae8f511dbaaa27b4e6b1bb396a24cb0bfbc239b6e6097684ee2ac3022c911fd53f8923ffd0d8f4aaab4530c3c4a3827b7117be648361c1ce1d9677f76cc728ef3cb8b2b20f452472e1a7fe6a5edcb243ff9d1f310bd4736becb3b99d46e9f49a5192b31b65763c8ef2b9233db7574b2d60c02eaf6b2243ab5610496b0a93e7b5d8d33635f1e8b0b776a121e}
\pessHexLine{d6ee81d24d6357a90905f55d9bdd5dadd28a2f00ee016baab1737d99fbefe9c1e3aeb8d143280706af1a88f2aae3abbf738ec0404b2751e88e9e27156b626aecf7505739b22776a451ab867ebd9bb59b9a6a45f76cef5d6f245287b2ccf3ce3f44d3f506b196749f918942a26e392bdbbc6368e9d6e39e1e47d3ae9531cbc5965a33fa1d00abe595fb3678ab982226bb7a2ff5469942fb375cbf327aad911825}
\pessHexLine{3d96930dbec93d96e52ea9bfd10ad56f2f94496aecd3bfdeb3f40cdca7b06b00597c0ba5078ad5f84d8d0747f81142cf9dfddbc8619684aea56ea71b8c6949cc0f78546a772d8a470b982f0c9e7e7da37c55f23f3d74efe7cd0f13940aedaf215c7830159ac774d429c71382abe235cd7f744a3c31cecf12afa8677753d5ba2d9d8a41d10f07afd36366f4e0b819be93d12cc98ef16fdebdef13e2315e5ee6bb}
\pessHexLine{a71ad259ea94ff3de9079aff01504b030414000000080000002100e0425496a221000062dc00003d000000757073747265616d2f5175616e74756d416c672f436f6d706f6e656e74732f456e636f6465642f42697447617465732f47617465537065632e6c65616eed3d5d8fdc4672effc151d04b89b8966c7920ec8c32632b22bcb0703b2e4b3f7601bc260cc9de1ecf0cc214724473b6b9d8000010e776f41}
\pessHexLine{fec0e5214092c77bca7b7ec0fd08fd927455f537bb49cec74a6b45066cef90cdeeeafaeaeaeaaaea4f4ea2c7c5faa64caf96351bcc86ece1fd877fcf7eb399274f93783d666759c6f065c5caa44aca57c97c1c7d9d64495c2573b6c9e749c9ced6f16c99b087e3fb2c4b67495e252caed83ca966657ac95ba539abf9fb459a25ece9178f9f3cfbe6c9383adbd4cba2ac4ed558ec228957d1c92751b42ae69b2c}
\pessHexLine{89a274b52eca9a3788f37ab33acbaec65fe4692d1fc71c32e3d5e3823fce93bcaec64ff25931e7703e4ecbd9a6cf07bfd95ca6f55765ba4aebf45522db7f19d7cb2cbd1c3f2daed2d9f8c9cb4dfa6afc799a8fbf2eeab86eb4ba8867356ff6ac2857cf36abfe409ea7f5af7977d5f83caed259147d72f237d1df32f1f684c3c5aef86b56ad9359ba4867719d1679154517cbb4628b62b6013210c2580a343a49}
\pessHexLine{b630327f7a79c37e681d5b0efdc318d15e2533e83c8af27895549ca689013a7f5af0af56eb4d1d5ff2b13c8d75af51f42a2e536cf7fab3b88ed929bbb859276fd8eb04daa4f9157f729ee67179f334be4cb227f229347e03383861cf731864c5c74f672c31d071c939ef047152ac9312f13162b3b82c6fa00760b4eb94a3619e56bf2bd2bcce93aa8ad665512c003b9c8825a1061ac6f339676ac0e05a129fb3}
\pessHexLine{ed2c8ba9db31e36849f3f966866f0057df7032b0418f590cd9f5322993883198cce759ba661cf972227a667c46380c63bf675b36a8e3f22aa979bf1a994c8e36149d3d2ef2ba2cb28c77b3807e2f93fa3a49b88c5d17defe2b35c02c2f40c8e97bd63516fc3358cea085f8640c98656ffff4efe25bfc2dc1faacd870829fcc42d02dcb24e980af2e168b224b15886772e0f39ec0c6971ad8330dadec45c12b5a}
\pessHexLine{7b1b3b53a3a646bfe781a68624484e214ebe28e3bc226d902b0468868b676551552cd63829930cf80958e97a094af3c72459f35f11c7155b2f6fb89e8833e472fe59ce915997292753f28a0b3757c9b3659c5f71cd02589d270bd91d7bfd9cf37ca9647190c537c506504acfdffee95f04e79ee2b415bb2b6e7ffb877ff308c158f64ffd0d9192e3ada4d8a34fe187606c7f5b644b872b81ef1e7d2af03fb618}
\pessHexLine{d7ed24d439f4410348be0ab215300e67074e663d6683199be32a8e684e4b304e0832399ee090802e2a933a4ef30a7555b2e50b0cab8a4d39230dc778d79b15e873640253df29d2ebae4e03f4b4973ef58ef3f4bc5e7a4969307d987cf374b1e0ea2fa78fcc16243d4627baad4dac455a5635ac33059f9deab6aad39ce3015f5ed0436a72216174e9874d69246ae983a0a35b834cb37ac3858f2337de64f5095f}
\pessHexLine{79395967455172acc19a246c1dbe6a24eb84ff27afb31bde55c6974b4edaa28c671960f9555a1639104f918aa477402d2a904afceb4b1880b31a2e781e224a69fd3a21d6183fa17ec62f69e9e606dc5551a6f572059f8e095e3108fff611ff78a0b90446198e0914d188a6fe8d4737815622de543ac9d06a9c68a0ae70c093e23ae7b3f729a87f7a51715369c2b264b58aa9c5544a4b0819b622c3e987955927}
\pessHexLine{e6acd9b2812daa8411f6c869457d3ee27604ef62c60d12f1e81fffe153562e32c2d9d71a558024a5dee76011ad85354d08e4ec93805dc25908a51007abf96009228990b38ad7d37d1014460ea10e20872e9e72296083269e24a2a8e19883e1626938a4a71692006bc617ce3b893c615e1539b5e59a4da89d3ccd40770036d174e1562fe198daa54b2deac44fbd08797aaa74339fd0ae33e253529ffb18e2343c}
\pessHexLine{61f15d79cd5e58341cf1994c04bfc036eb24aeaa6296c6a02da40a99ddc09ff592150b302124b3207f4885a3540c0a9cd22af8ddf3052a858abd26f1e746d436996d00ebc8306f14f11d2db22276e2eb0482ff1974f664bb2e030d91502f26a8f2d339fe4ab83a00a8386a38c3d36a50252fb97e8aeb62255f7329b50185b643c20a6c5bc0062accfd00ec0394f5cf5fa1aa11aa592923be1826e542ca102d87}
\pessHexLine{c55519afda748296155c199fd22f7b5914721310be53f65bbe4be59b02b1fd6cd3c082dbf85a25765a018d3c135d09e02cd56cac4a427d7093a12e855401862bd036b394b3c80d22cad8e2989ad9a38f05c248ed5c20bf8571e728e216fc8571a715cd5812cb9eb3589d08964742982c319c100e6dc366ac302aa8624dc941b717cdcf08b72bbeeaa7eb2c9da5f50d6cb8694b0c9b9d92f3334a22df065824a8}
\pessHexLine{9731c7004a5c527521f97101727827708ca03c5296c5570537de2a3e4096d47c568326e6873b609ee6d907f167b9611b0bfb577f27f10a1e27501142040cd559d5c9ba0beba8d9ee08da0996478c34e481681613db81c141b51adccb750757a245b96279c15e6e92f26684da02dc1b39ad46ae490b6211bf8ad30c1c4086fd22314e5f4c67c5862f833f256571ab88a71e1072fe46b4193f5616bb6b40239b23}
\pessHexLine{6c6c20964b4e8b5ed6f4602c9081a329e7416f49bbafac2230131a6a61c25fc4eb3557e24d58a74a30a7c5629a274db314785fa8cb91969f91cb46a281f394a4eaa2f831c9278d554733176ef1d24b94474318459ff69e88db32b016e1fe6b5d5429329b875bd4f4a7b3b89cdf21d53846781eb107dd5423dcfb15a9c027377c38831a1b49bd27a5852555068eb9b6f0753d4961178172c40d61be5b0d21d190}
\pessHexLine{386292772077e8a1e66ff6da9e8a3eb42fe1943cdee87bf3eac59024d367479544f2c7744ba2e10a79e0eca563a2219704c3357c62d9b6ca7485552ce8c4411fbbfc43b892b5cf46783ac01babbdc08ebf664afe367cf70d0c65bfb7bcb3412fda14dc5afc3ffc5fc391263e337b6d7c1a7632f086bfdbd0960f3d0d86db1491273cf9d5862bc634994782aae0e87f15671c4ba6380012a7bbba43b54e08ec18}
\pessHexLine{b6f21ba5407c5bcf315270cb994bd8fcd5cd4aec44e89504603b1cfa5c0b6a636c9256ed8ebb3ca8973753ea6b295b69a73e34d6838b0ffef77f84d652fb54007264b8dfc7ea8df14cf2cfc8d866cb2127b7db750f06f5b8791b88a998e92250be5f1b49ec17bfd0c701c7c49f212cbe795693dbeede588c12e70cf204ce20f51e1c9996af4a7c5bb9384973fe49d5903562ec0ed9310f1d0c71d07f6ec195b4}
\pessHexLine{ed2b14625ea49f8db983fe9be2919468baed273a8d8e24234e03ca123fdfeea0321d966c0c68506dda479b8a0eb762ff44a8d20e47340b7e47e7b764c68321263e450499cec9b88e74f33193a78f155bc537ec1277ba6bf43c8dd8252ca779461a59f487db096ee695e0e8d1cb19bd8563d1afd458affffa17ad8dc598823d7071fbeb5fda8fa6be2a8b754343befde33fb39b919cb13a90c169de005fc93737}
\pessHexLine{9a1ba68a3a7bf420493e35bb99eedc953a03f79a05216aa60b9796914d4b66d2d29655d510ec960efa20155e7b69f4a6d3aa5cf277befe657764cb355483c29aa318e4f3fd14c4b2af1ad8e49cac73d27a52f07b2eae5b5b69c7ec855ab7d806cc450185a5d80f5fda4c880db5d1b2f0d9cbddb6b1ca852752f598895c5d84424a2b3b5083363ae051b8a43823d41da89ff088443ec51d23ff38e74673c46d67}
\pessHexLine{19f1410622765d26f19cef404b543b893e0ee51d7e26471ba80efd3105415573f2a95fd398078ab04191fdeb9352afe16d1c63b84116560f5c79fc678f31ba571ca18c22c7c06919b519f8d068a38c8976084dfa5f2f8b8a48f50992490634d0796c0b4bcc8ad50a5c0c1108372ab9359db171f5663674151c1a00f031283883153a0dfc0e4ed15acde42ff551409d19968ec2112e045b7dca64bfb015df31ac}
\pessHexLine{2140866caae0dd766d12e55196501f382c7bfbe7ff92723ee20de98bb77ffe6fd17819f32d9b6cf06b08e4691ad96448379161eb5235717da0664c8b37213a7312033fc1065ccd4cf4639e003e4b681f26411b4eec33458fd9e762254cbe06017bf4a63610427b7b3e318e120d8c4e9a7abd7d1982af473d5962d2fc7472884f20c83b6723458af34e3e3a0b30d25917279d1d8b95ceda78e94c319305f57900}
\pessHexLine{eaf32ea8cf8f05f5791bd4e72d22d0cb9563f4bd9764f4dae1b48849d3d4312505786664d1a255707a5a4207cbd251164665c147b816f247bfacb01f7037398b21f0c95d5806151f20f33ba6bdf5f26007804f345cea2c7b2f7f61b780402d7d058338fde8c1c60f77f21334d468aba7c0052372b56463101330044d87711f7614a036b3f2c4288b673ada49ef6a39af66e94f10dd5383f99e5ea5396fad3c4e}
\pessHexLine{9bf51cf84373b26adfc6b6e6c9a43e00fc028243d6106009234b6eb42337c65fabfee5f41fa9104e39429f533eeb7454f3785f2f2f91793b55d315af8c5e834c6b05625247d04cf7156ceff67ea4b84c824174a6c1d8af571346f25c5238006e0533ae3b4bce3f19843615b48b84708d2ca9f581810e17126e79275688e2a28e70aa188aae43b7c901114346d095c3bd299cb44298caceddc9683619b2d57e70}
\pessHexLine{86f15c26baec066630179c1a1bc18d400ea0bd0c9d09863155707a2c0809d16fe1780e00a011aed42bbab16506d8871379741ba18d886f33b2d1387d04b8462e8939ea8dc98e3cf15a145f287a9391a9c6e13dc1be2eb80690d1e6526eec50a760986107197440d331a940e7b4625ed6216cb1a03182f4195a67bb6ffff0af2e52a9070387538965187514e0b48927465cc520d590fb929287aa74c33c454c13}
\pessHexLine{4159cd96092473f541ad11b5744cdc8a0024815c3b30b30f5a8fc0f762eba1024e49c7f48c9dd2d9175d4ac90eb8b2479bb26953080dbc1b81bb6742332d7c9a8bade21f938aa2a728e4c10c126ac66a2079032152ad547eff814e3bc9ae1163f12e152589b0276c239ecff5916830540da83e8250b93186d1f08f0cb9978a53700132c532aec8e48190a75cc52bca64086efa4af9b7633e5ab4a91108756c95}
\pessHexLine{2a639a48cab324bfe292e10985b1010a8438911e15f8f9161c3d1b4e1436dfd034f99a6eacf99c401b3057486ff2b6a9c61b1973003d02d4a91ae36c038af58992d5290e7c5c8c35066183c526a773be07c3100edf01abfbe6cfb16b1a02e48f4a62d8ca7769d5ce793ef038a4ba411a79027027ba8f4566fa6e38a423a49a40e714d0235b7313f22a2626fb229f438674518a4c09c55b64b4886c2d923c9999}
\pessHexLine{707963862a7a6551a5677d695a44b71ef7d692b8041a88a280d3852f13e5918878abe1f4ec014bb22a61f7c50ee9a532fb2a6284e42545150adc55cad6834076ca15007de5e4ac19095b265ac0562a1622e0307979346cbcce92454db6930f276fd800c13d75b0815fb9d95bd88b95fe6511563623a8cd1e5a9a09c8842418c1b6e63723c4e9c424845c33703f5429171e8c67c783e21a647af136427442d8af}
\pessHexLine{8e8afea78086af05fa45323fa0e6497b2a3c7c26a20510431dcd71803706c11bcada1c73f846f4da6c660d361439828243a08b40be1a7e16b06e4548acfd719823867c63cc512bcde881db75e79792975046c93dd280bda5133d7268be22c50db4b954865ca7834291bf7c5a6468a8fb209ba3ae867c45feef887dbec929e204bc2f53ae4d27725ac2df73ca76c04e18a5776466b06421bd46627e96d86b83dc}
\pessHexLine{de602f8a2c2bae2b278fc83425d1a98f661199906d76a23059b93af0ea89e32e527d6caa7050f63e3bfec636b4b734058d58efa6409ab04731dc90a7303eee85e2a219dac1f8130865fc24004c430740d7365c90436173c2f72578faa436a8c2aef9ce4a1e80f435cc1898b3ba409e1369ed8c62d84f5e6e28de4272acb286b616be4361e91c12594180cc45fc857fdef7196c12cac7cf9e5f9880aa61c173bd}
\pessHexLine{dbc8229e6fba1b0017c2d5ed834178ae7703c30c0a9c86e05997e92b609c90654544410fb45c8dc2bc3f1823138e8d8f866d706ab5ead056c80dd7a5c9960e2f0229ef5de023297ac30dad7b02dce48aa3c12ce9d61b6cf1414fc8bdbcd41b786d448a5542d890e4c7a535448abdb9d43846e4b6d380fc68fcb9c69f853361e899f688e7bd65cea172afe0592f33be5daa616662cf118bf5a55579c8504d0262}
\pessHexLine{173e42c5dcc24aae247ee4a65edce4a2cdc350fe2647e529d2b8bd98099aeecf4517cf3ffffcf9d32fda18c9a3183ff2522f5ef260cec34ec15647e528b518f6622ad1dae52bdbd16b2f565d05f304766c8b66a06a5829ef252ea76d03ed5a386fb0cc93aeb27901e0bc890839d620badf0b56814782639f427abb94d1eb5d44af4f09bd0046fae73eb421a9b136f5649e867569f34fefe1e0814593e3b29107}
\pessHexLine{cc164e7ad017ea9f3d3379f0721c7ef22d513d59ca67f6f7e32adfa0b7cc587e60f7d0523ed87ff6ece5c7ce6e1ca685319c7b6b1e87c271d5772334c64790e424bd1559122f46dcc8025b2bd2616dfae05446a0c0428f895310674c7559450951edea314b71884337bedcafac2dc56655f577005ac7a11e3f9e67cb744f4772e8767e4bd8dbb4d3ca3946a48aafca4aba9ce02fe368d2880b32fd38ee018f5b}
\pessHexLine{aa4b98cc664049c0edbbb55cbe073966770c0791b4f4ed4d0ff5eeb66ca4bd9edc0ebff7a8ddadd68ce1127aee5844c2d0db3b4227daef1d4aa0f68de9b168841bce0671b49a3d167d6458f21d2191da401d4aa54e4d782c42c94d9c3ceb021c6035005c65ece2b9d251602c3ac20bdf88cd16f50f9b758d9fd0ac6198d784718c8de03b70f5eda9ac622fc2b6b199d8cc7b4338de7053440462ef54cb518e68}
\pessHexLine{c567dcae7a9da9001b49fc7bb7a92cded9708af11b236a2520a41aed1baa72691a4822319cf8cec3681078e71eefb831650d1e9b5a49017dd5828f59bb05ba3d0aafd1e3a8c51818b5af41a3c808790caa415df36ad0660f0a6d042985a64f50104bf804af5215766487fc97892cf0c839a9ea0c84741d50032b48a82352f6186eb7162a42bf76c06b6b3832862419cd7b9c57071e37428cba706fc4a9afe37a}
\pessHexLine{d98a760a27fc99e0dd0e64ef8b7efaaa15ff760463e3b941014fadb758458b7b4bbb18a92e89acd21ce9a417590b0e6771da9e55d42c0b477942a236b39be503e1325bf843f58f6faca4cc4665738a53b34a409af5da54be154e08537565c536f009abd4beceb26d88e43d6fb280b23b3db4f5a0aa29e2928ab9c96870858db66ae18cbed5f9cd569137d5050121e1c56f86b26cf648f6f129a0883692f2c349}
\pessHexLine{8360566b3b6b42030c0dfdf05a55d0c3e5ea08422e92662e8459456fe23cb7c824fa032826cd1818ba50090b9a4e014d53fcb391ab2492a2917fc2558f880db1a5bf9055a31c08427adc9a473dd233962af31f98123e1a11d46ffff847c11dd065677924ea2d5822c961b8409d24d7fd7195e4108b9afe0482bd75bd2191199add277ba7094d539f588029974a3633333176eac42d9262307a2a42d731ae6289}
\pessHexLine{ffe5d2b3a4df032573f866321c3a8a4ff6327550690cd0af8c16e28c3302fd5f0ccb87db36f9dd4ef72fcc520e56be3febccf7476e6fcbf9ef508dbd73ff5bd93a5c18c0cfcf7671001f53072a04ecc6d93b06ef994a59c7e5edc45b132b193a509081205178eac7322dc523e02ebad6021291acacc476abac84ccd55d5de9d659ece4d39d39cc5d99fb96626af2e23b52aa4135d800bda5da4a9b2e7517fa10}
\pessHexLine{5d7b70a7cde587a95fb2a6f956b3ae0191b1c1f29c39b9e9c0b7301c7d259fd1bac8e71544b41a3965d2d0041697d5c69b76b6915cee70b718606095296865e720a7893eeedd13dd0cb128b07a2dfad634a2e65e0ea357c7e230dbe4342fa601ebaa72d17e95922146db3e5100969bf825f95ccd32b17e5b1e3f98ca07bdf544bb088f45bffee5e2f66d1f37c85b4ed30de47638cba9b96488b525ab9ed97944}
\pessHexLine{1867ea2c4e6603cfea836f70465bed612bb95870ba8b5b234e32624fa22ba7fc5599c8a522a63429dcdf151c42410b0fd993975368951d81d428373490e812d48bd80570d5a2a77c337c5794f789cf59c786df2e7b0353312fc88cdd62adb2755f27e4bb2a80d3edd1340171c4b377f50003d9b19307abec328a20538b5f604eaa3eca59bb5b5f856f4b1f855b75a79d250e85b212a18e02cba8f2bf11d58314}
\pessHexLine{8783f302d70df9c6520fd66e5f319b8746e6dc867c264df3527d1de774b30e5b8331709d56d2a9c8d75d0f1b47ad6c0cdaf1aafc4695fdeede48bf16f721e0269cdb7d7471309988e2159889db914f67c8dde1dd940c844e5e1e4cee11a137a63f26b591a396424c8950f4a0e6079666f00d64d177dcec5b586c98734d48122aec2bb83f99f60146cefe8cae669b3bace1d3628e15c0851aee29fde05418388c}
\pessHexLine{7721821430fe36ce4fae8bf24766dc9f8c5697ff8210947cc6be639709d550c268a00803f4e523111734c2bb38554a13a70fb8646174ca7e173798c98b9b4f36e29aef24aa9765b1b95a5a176c3004f2d2388bd500438d876ff96bbc54dc0e49c3af0241719df5c275556d73ff219f1abbbba518c66c868fcc36e2bb6fa96923040eda5b215e41173b927b15d7b365672dc217f2736fe09cbf0aada8e7264f6f}
\pessHexLine{44e018fdbc08f6ef849e399f37461a3f302e2b6ebc7c38b407b46bbed21b995b78ee807876cea6f2cf0b59c450346d80cf1af0bb9d0359cc1b2bd42048f3f103f1ff87e307a2d5880571822cd1a8566a31860717800dfd588cf670181e6eff2930193fd1500bdc665fc7b0bd0585e0b97697afbe315cc789e9c2dc3e8f9a6d4cb33c20bb5371c29b2553eae54391e54160c2366be01c14a44b836ee680437932}
\pessHexLine{fff64fffc17e15ba0d9876058161e506613ea7cd352e039cc47c59cb717d2508407f4bb56b387dcd1bbfd19f17f18f37399cbee05dd37e875d88e40d979d8592ae62f97795ee76fbe77a16edc5f64d588c8f54bfe12f004ae38b9652b8fa6c52542590078eb2480138360fe4d7865e9357f962c1631f6ceac25eb51d0323533e5d8a3f1a7c1e39be8f00dcb27e4262a5ba43400a3ce23b3c8983a29c2ee2ac4a}
\pessHexLine{26a0ce8c51a168f2e6b252e57b22edc730aa884b028c98450f2a237e5017e307ee8387aa5759d45c220b3d23e522e34ba6fa6f242a3febf13a7ac747261bca5ae856274da0cd4f9a9d3ef4f6b20f28e497a5e87151580956a88afcab7c2baf4b2c358d5cbe7158f80c490c6b7aa2fa09dfb4eccdb136acb6bd2b5be8a2052f8c08b889afa8c00b3b666dd296f12fed1dfb9311737e2b1175bb56ae396397a037}
\pessHexLine{e71cf30570a059374dd87fd0e897950cf34742458a509eab3951c9c96b772b5c81d6b8075ca44936afbcb7d27fe81b81c1c1cad8361ffcc14f4129b0af9af75b1b183501ff04628f7e084ce18796dd9c2aa4ff21d0d0f417d1064e9fcb1c445e8bb484ffcff8b833e91791d776a10c41b911af42ccb0d09abbcd6fb1ddbe2547ca07409ff7efe3d11be17d39c1e682a1e32a0e746ddd02d3af67e25cd389e638}
\pessHexLine{9a8ec8cb4d77d517145acdb729a56249f02ba1c146453dfd9c2d13d962961727c5ba95b1f10a03883c4eb2059c3c8b1664157e08ecaeceb6ec4f3f87f9b917f740bd3278ae925a8fc044d0abacf8b3e3cd1aa13d2d5e2bca82a6bf3e1aabacfb477d77bc320b1fbbbac36e0f40f302551f8cbd7d638e6b2ce4196bdd52f59d4e6406a871636fce054b9e01677c342c3a14b881c7e7c45287cbd6bd46df3b5c7b}
\pessHexLine{23b9d6a90f3b27eadc4c425718b55d62d2e55493fcdef0dfa12ed3438acb1f4d025a27f01db4ef02a3e33e23d30349177fda185da5f37996583aadbb1bdecb8d83ea3e97238910811aabdc532c87118c23693b199ac10b0240f9c8a568ef0b6c5bb1d8f48a6edbd79fbadc24b853c11b21a5bface2f8a92b5a91dcc5297217270e37dc7ff0235d20a26ea0e934c3d46a05ff37562b00e9035eac2e00e3cdb50a}
\pessHexLine{666d02826e6ce93e7b170b9a11ec72879736c0dedd59d9347c5dcb9d86fbe36a67ad76a880eefc62772175929c11f4fabd7523a1125498d54040a16fc213e0d083e1a133aed5d1a25951c11e147c1be6f373e3b958a994a299bccf857cd7e18cabe8839732b7e35fdf2668db0ec624d8ae7684752fb943dfbe568565576074a0c7ac100ee5efb572a92606e3d28c081a5aa6faccca2bc48dbbd6ad9e04cb5374}
\pessHexLine{b4d372dfe913f0b10333b3c8d9bc01de26b63b76afeb3e0521454fcee85a57582ad940ba5f888facba0c44b887ea0f2c58088b97012c9eb762f1fc68583cefc0e2f9fbc6e2793334c1c6634818e10ef7988bdfa5bac05d0a62430ec11cde4f02a5966b489d49b8edd1148d71e1bcd944a8c691a9514634ade062a5ef71b574a48b1a78f9db7c5e48235768ce479e49d1070243df3beafda68706b86bb2297ad1}
\pessHexLine{533977a6727e17a6d229209675573509e3acbb379ee9487992c41d69e434a4ab31b298e6f70d4db7cb2a77d3903066316413e6be32d62265dfbb7a06eed453f3315ffae87d1c6741c86160c9bf94d2c96dd84c47b19382fe970e43c9e394515a7b5343aa7c74004b7964f7fd51f2786bd171561c225968c941ecab452610d4e7c4fafa0b44e88c1afb9816f6bc7b9eb79ff6cdb93aa10dfaa06fe6a5e591daf9}
\pessHexLine{6beda8529feee0ab129f8426a38a2d4c659ff0e7359a02536b1808edf0d55dd0df89cf9caf226b73de7d02a78f1d9726decc4c4ae1cf731f5b03dfbbd718b8c11af6e0301d3db8273553b60e6468b67e8b23747d684e40560c23e0dd64438ca5a2f048ecb9250a92c579b44314640349874542f614a98643b777de7c8bb7b7771f3fb378ca4a7fd2a778c6f1622e3b04888694c8889cf5ebe0c0cbf6daa4ae27}
\pessHexLine{b801eba42b3b2d18da2957af96ce8d404e91c0ea046a621fbe80c825de3bf97bd884a59936c4c4d5f4ddc1c9cc2f8d96263d50977a826715075a2c6c0d6873aadbbf42334cdf9d76bab452fcf6d7c407e862ffa7f6a4bafb50d344ea7a54bad6e62a024a9fd5a5f9ac4c906774f9e2245e50c9c6888f2b731b62b6e078a35b9b3043a1a76a77f21aa07e5d6f73e903d7eccd20c79db45fdf3489bfbbd57b71bb}
\pessHexLine{3596e0003beb9ef6147421eea39d9262cc631843afeca87dfc0691ed034fb198a6a129de83c5e6163768bf8df709ea368f24d32627100e7e2a6a79d17e2d92798b32ef495542a25a5f0589ff885d2fd30c2eba82f37fcc822c9315dc3b239beea620e4cda91fd5c2adab05f3cc5ea9857bec21d714efb894fb010a84aa6cbc17d19cb415a20fe59db9d5e9cf42d2883fb81c552c2fb4287f87c2dc53a4ecdb69}
\pessHexLine{38cd3e8a962d5a47912d5f7281f796bafbef5e64204584e4c5b8eaf4e72d403a1307171ba3027ddbdaa62ee010d73246ced5aaddc2d4b8a0e7a33cbd3b790adcd3b7d3ad151f85ee50a123b3f2a279f743bb55a9ae4245bc475424435ca2635e6f496411afc17ab4ca683817045b7d51ad79eb554fa9f65d8df451b0df9d60872f4dec7be189be7fe85777d570fd00158269c65ab5d6ac45974fdc5a76b18528}
\pessHexLine{5355793397bbf25bf73f73fbb85b3c48509be9b2a2fe5f16d75fc2fbaeecd9e11d903b012c55405093edcca3be13421abed4a025e50f04aee3e47a8f24e3230950dbd1754ff9099e5fdf6a92f2be92b56ba6723fd2b61939fb25297f88f4bd9b49ce87e868b653ceb32bf2fb2e06bb24401f454e8e9d058d3608a44247e154681759c74a87fe2005eb38e9d47bf3a79b88f6ce6ed9b0b29d541ded5deb18b8e1}
\pessHexLine{edfb9e5f799071ef9ef576bfe8a4639c8c1f783ade54095ba7cc76a0a4b779b8e85c16e2d0eb209a1d4c35eff49c084911e1ec4fce732b1ab35dcb3a74ccf1a0f93902eacbfcc6804da0937b6fc1fb0d927381bded1c68ba53219c08ddcfe63333a251280ecb8afeffb466dd4256f5f1d6b54639ed8fcbdc87bfcc35b0efbb19f0835e087d15058ebd247a6a47bc871511b58f5630a1b5d14a977a066c656b2c}
\pessHexLine{fb1e366f6ebcba622874f595ca6f0f4e73bb5392bb0053294c17465fb59a4e2029bbd81f54da04cfc5ebdd30316c44585455888b22b80049aebef44bafd7f89b1e8adbb6cfb22b7af87f504b03041400000008000000210001b667fefe1400000299000043000000757073747265616d2f5175616e74756d416c672f436f6d706f6e656e74732f456e636f6465642f42697447617465732f5175626974507269}
\pessHexLine{6d69746976652e6c65616eed3d5d8f1bb991effd2b785860232192363b0f7998ac8dd338cec18077b3b7766e031873724ba2469d6d75cbdd2dcf083e03790a726f87bcdce3de63f20bee3df927fe2529b2f8d94df6975ae3dd640658afba9b647db0aa582c16c9cfa6c193747fcca29b6d4146ab31b9f8d9c5cfc9bf1fd6f4390df733328f63c23fe624a339cdded2f52cf886c634cce99a1c9235cdc87c1fae}
\pessHexLine{b6945ccc7e46e26845939c9230276b9aafb26809a5a28414f07d13c5943c7ff6e4e9572f9ece82f9a1d8a6597ea960919734dc05d3cf826097ae0f310d8268b74fb3020a844971d8cde39bd9b3242ae4eb1030333e3d49e1754293229f3d4d56e91af0bc8a8a7f0b0b9acfaec23c5af5a8c7fe7db1a77daabeb80df73daa7d9b66ebd96fd3ac6fd527c71574c18b6db4297a3791264596c6317c388508a3997e}
\pessHexLine{f45c4549981d9f874b1af36f517213049f4dff25f884bca021b44bde1c965131dd67d12e2aa2b714846f53f0522fb7514e36e9eac06414a589444c80a7f48ea1016f9747f2ba161189c7eb1997c99cae8a284d82200977340781a7061df036855abbfda1089700cb5158b76abc54f215bc0db388577df79c6e0af20d57c74bf2f2b8a7efc9bb98bdbb240e8e1056fc7d40c8bb4c547115e2cdbd67dc9b925f46}
\pessHexLine{3930695590db08141a78b20b413fd7f26db82940a305270945ac09f0392745cad59821136c221aaf49ba2121d967c060a84905b419017ec574b7c34f0cc16f01d422a164d488e41848016242b284529a671ce87b32dac2db70c630271ffefbffc892ff1c934b5e6be468752651908da03123e158b5c2eb76abbd14b52f1f811c41fd88893ad9b277f014eef7f1916cd5af5f45c98cde15f0bc0d414ab76fc398}
\pessHexLine{d55ca5c94d36cf6ef877f64ed6cf415742f2aa019f09c7bbae10e3fa3539e48cb90ce840fdcf59d0410078bf2a096810655fff73a0bd0580a3d05f025cd5cf2b02aad44f805e061580ad8b2df9a9209e177e647f59ea2f12a9465992944d040b6acb55e489107a1742c77f1516b370bd5e307416ab3059d1189147897b0ec244c2440ad3148489dc80e523794ae027b490933451b68554452b90a205cdace125}
\pessHexLine{3a22b91647acc3056f4d37caeeb431384276a4294614a68ff50baf5818e2c0c4f6bfc81d29c2ec8616e4d163c14fd9c8ecae937dc166b0d15592164c50d8602adbdfae5c305849f1ae9b3913ad8f7b55d6b88aba65a38fc50065a4a748379b348e24d0b9fc71a5880b97f01fd92e1d248acaa750391f9f52fbeabc4c0a972dca34178156ba6a9ea146ad554f6baba579e8bc345afab2e22106f7a9792ebb7e4e}
\pessHexLine{d573c16baf7bf5d81a02610db8bcf03d2b5f0d9df3f149d5afcecca78afeb9ca341751fa074f53e91e499fcad6a1bcc822f8a82731f42dcc42805e9843018105e5aaf5afafd8407e4dd0abe245166a907b9766e12a86f62ec9aff9af2f41d9e3f7e812b5f4b847dc2c5cdac3a05451444942514647f096d51c83336297c2f6841fb20a73f9ea8b5f3c26d946f8a21c81b332086d512d875a79a415fe64a6f3e0}
\pessHexLine{601002e66d9fc0a01602c4a69d31858ac00f9a81af2e1886d00a80460d877c17ee17e7121fd6c273984790912d45ca3de7856680425986c6637c6b7108582614cda8572a21f9c73abfbd489dc2b24105cac131c10f0fcbb4540dc432f587b4c634b929b68b2efef340fd8f90414bb09078b491ade0d8d2d3188ae16d70643238e77247d14d51b2c8b57b1be6386982492113c514c003da31c9611e9e14d18a39}
\pessHexLine{6511f864e89605c68488f95f310d1df31e72488af4b0dad2b521b67941f73d3bb23a0e8cee18e358437ffb5f7bdee41c0d660c3838658fb03df138fb7c02ff5c8c5d56ef362ab61e4f8e19c356ded8f2b8c016b7b2d4a52c3f6385010151f2afffcf7b8bbc92c84f38bb2646c481bb742fd84b35dad7475bd82c5a41bebe4f40fddcba0ab772cdaeb9e417f9f453d5560f1e0abc7a53975fdf2f305b7b336b28}
\pessHexLine{e9aabe4159494bfa6b6876adfa76b6710e2fa5417dcbbe8aa1be5c694d1dfe98ea7be192068efc896aa5c260f50a7c3e50e753e10b870a77e26347b5aad2975fdf37b8a64138661e805795013c0b794b8d0eac01999c362033df63d1233af9e18fbf6ff2b11c3a2e192821d77a604cdff5c4565541a06aece6b2faea7a421679c158f9e8b15270b43d976c999877acf82c02d1602eb66172430d645841372e46}
\pessHexLine{c78f6a1c0c0e63ec449bb56d3a1fbce8ecf3b1400c29e1e6e996bcb25d250d06cb4af1c55877b517b1bc07a001af717039452c4f1b681441dd4277755229a5aa8f589a4eb72d9677c8d1926c9e532c4d5c2a62e91e385d62a984a1563e2fc64eb12c8169144ba33cc251f0ab00a558a23ca298f085ad55989004e68e19a16f0e207f211a52a38448ebc8c31dad448b5d6b8060a617b718275b181ed842ac79b5}
\pessHexLine{9839b79fc6643208585d451c239cca4733e2d529b828619db4a42c50aa5d556cb7762804da5a1b942896170fad57612197f51010f646a960943f6791ee74476f42949da720234769c1b86d03acd38a558a72b6c8fcbb143e924d96ee58b405eaa54b4c2a624bcc4194b8d615508ce0fb2f457d2de40b81dbd0e2a3b07248487d28d040b353ff4b88d200b88388dd5c6f340dadf4af1a2c5718b5f3de11d687ef}
\pessHexLine{ffdc199c6c55c2d36edfa9987ff8fe2fbd7deb93e9990f419042f43ccc69d25fc375e8a0bee51579b7fe323417d22edd8ffe4af35fb7d6d14a7f5da38053812bcb247d1478d47e04657f0e9ce4fad72c3fee761df5b92374377cb9cac9119838d6cf4e68dba46d108d1f92e2f9594856aba1f7c14f9549c0946c99823f019ea1a9f77cc2116af3c0a5da6143026b1526ca548d84e67993a548370be37ddbc5a9}
\pessHexLine{da91bc36e0cd12cd4c5ba0da117a3cfc603f88adf02484f418c31dadb01984efd3c560836d57c0f0d11a14dd852e0610656360eb2bcbe8b5ba84b979f0ab1bd4eac3bfc30973eb916f58d7d54eafe8eb91daad48a1727dba18d675ec00b82ccdee4228cd148455a590b30723c9dcca5387aefd5ae64ff01c7af2c9279f90af71ce3ecde84d949b59bf9b342359784b96611ee5d3980901c3e5260b7739136dae}
\pessHexLine{46df6208604bb388f98cdc2774a47026e4f50e26a0c96b95262cc155b235798bef76240169fd2a64d9be381766335cb21b8b1f23de1c9327e01330594e5f272ca59f4f4b95a6fb502ce7bab5c451758517c9c487247bf4206a67ae58068c4dcaebf811547200c928618a0690795eb498e91b79c1012ec838a06a41ab039b54178e10ee8ec1ddd9704daa0dd8ca323e4bd6f46ed1bafb112e2b365faf33666765}
\pessHexLine{1bb54c10d808ad4a0027771b1a7369aad6b85ce12a6d8f47d73a22e220ae9ddc3451e7e3b54dde60a4e98c6f3bdaf3ab38daef793a68251eb84a77bb038bc832bb2e55499a8f70f55d352cf8f4cd217abbd840933c9053d3fb7a8ce4639254b30bf29ff0514e0c2b9f1295d7a1a069ee4929d1deb3c90d86141be7d42c9a373e211a908ef0baead549a4edaf7bd032a8b5a0ea9114a374a858fe15b2128feb42}
\pessHexLine{939b2879b6a6491115478e495319c53b9b4906b66a8bc07656646192939188bbf3e825f97c5c11aa6a1cfa14a9424bef57bb7b112ba31fbd12d649ac7ca6e063c915ee08fa210a1626c03347864eb9cb99ee69167ad673b99f6f38035e47c512a8cb927f05a3def471f99df0073cceae77fcea948cce0b781a92f1976640a217d5f218fb13ab10c61bb1bf695554dee99d4ef24f6c4172ed4aabae61f44f5397}
\pessHexLine{75ea39301f3714b8f2ecae389957e1f21cbcea86c247c7e00c3c68a9e7d652541b45ffa6327454343de9abe90e03de53d51d2dd9ba5e0b6a7865174b94ee05ca522743d7401baf2a938f6b5c89344a73ff7320d3e0e7d8dcb7b1a352f26a70e6b6b20e6766eee0b6e48784ef47e7af157b64614765a1aa8b6d3ab86886153180118a55bac0987ea9781e9f6d6b6f983d3a43e9e607d3c6e1ee6b23d0c8675fef}
\pessHexLine{e1d5dee1e888fd0e2cba6835a8eaa77be9285bdf3d03ab8a231af170fd715f0e21024a3501442108f44d608941e09780d2b8539ae17b47200ea185cdce44aa26ce633e7cff6799b038215b2c8f3147e1c4e64506f39c34d3b993658ab461c676827af13e85bc260c10ff3322d0cfee7b593ed7e9a25743b17f7e66fef742eaea1f57281aeda9e9f1d51ad4c04ac9ec6851d5824e27939a784c6a72924975b823}
\pessHexLine{356b33baccd94d6bedc0aada292587a30498a32986217f14d6b61dc52d68d6540fa26f67c0eb1fc0369fa9b7ce62b2ff69244be6cb7bdcdc6a465a981c8d51401875b9e817b8b3d23cf63c76ac475532cbc4bad4c869c87b39be6734d25d4db0c4b2bc1ad4d720b7d485ee52d40ad116b27e76c8fdece40f896fffec7de8d82a71924972e6b9bbe7ec996b0dd96991128f45da9dee370e3b237fb0480f16e9c1}
\pessHexLine{220d6091b8e6b20d6bc516ca4409686e919390eca2f53aa66206bca4c52da5c69a27cb74347c22d0de4dc08e0abbe32741de3852a1f0341abd349f93ef28dd8bfcc71017aa27e4761bc5c2dbb2ca868064be450bb80ff3826382c8b2435a0d5cd5320c7efd927f42db877e19dbd3b4136fd96f611cd94fd3301a2bfd235df1a74671b58e5f2963366fd5c065f16843e4149d77e517445706ba12dc1ee94b4e23}
\pessHexLine{84c6392d97b1a14ef40e45b11b8befc532f7602931e07964387a9459b68892dfb1c368df7664de3b23bfb39e853a62a1ec7ca9d746263836bce8c731caa2de2ad9adb2b5f30a5b92388b81c973fca637c4afb7d48b7c5cbe8daedcc55ffc028da12e2d39c5ffef2d2ff5bc4ce504c14d443b42d7f95150565a59a577937be856642c3b6dd562778f6ed63b237b7473794f24183c9d0442463582cf8a36af1387}
\pessHexLine{ab2ccd7316492c1ba5caf2b009ab35ff05dbcacbc51ef693a99498ba0a5e2be55f7eeec6f91eabd2dd00548f3fec8ba0a73a3f74b8ae8593ce46542bcbbda89ef726db91ac72ef7cb3ce4aec51fda4daf284c5afc3d577a0d0797ac8566a173ac1ec40dccb2194185fa9ad1cab3403a7649f26fc58f9629b512abc152c78bba5c04256d2f2a272760eb674a510e8547a538178c621c0652b64e61a31b5b8ce68}
\pessHexLine{88fc44419d9181e8f567448d9d8667e5341a3cb45c9f4a9b5ecb221ca018f401d1fa3a64dea64816ac241eaa366502a2d914df62269a09aac9941e7c1c2db5846d3622e7b506116c5f86c138765688f1911d956067cd57ba76a130d0836d6b6fd59984aa49e8d0b1c6e6b84a4187ef5b218334e1edcf33adeb6ef3f40c4f0aaa2a6292299dc313c5a3b7889411b645c44cdc354f02b49d3c5ee0dae5c6a1e088}
\pessHexLine{f4de1e62d36692730f56c491abdc77682aa53277174f6d511ce2a4d3ab4f917b6f1e37821e5b022cc5422e79edd162063d74c8329932d8c667914e8dc2c926ce7964f73769532fcd8579976c5f5d3dc08eb0f9f087ff11f4e27135e8ae73b8333e355b307a16fc672f7ee8be56e0f0cdb56b32e79aaf073c72c3c633b5e883b2aea501605a7379de9c5c9244eeb28f2f6c0e8becf547c4b1e8637afa1aec233d}
\pessHexLine{e7f725289157b1151f32772099b8bc4497f5b2e7c41a3137fabd9e06a3a03b6dba3217fc16afed6845b177b65cc70a260e06272675a3f5b525afae8d493e8adbd31a9c3402f9c69fb1a1846da970005022a89d909d396e590c7da1f4ab1fcf1cc05c4434f497d059bd2e824a6b8e9296d692a966b5115bab8fae113366d756d5cbab29460f1bd8b6927c55deb127cf0e3f9f57f3bd24955dafae047a55bb3de5}
\pessHexLine{83297a662cb8fb0894c92b129dfbd4eab6cae7a4a382f929dae7756381ff0b1c7ed9f9063f5e6f7600a7d3ec4f667f6605cd0bcb2b76edbd353dad1e5eb3bd1718313281b7de1efce0aa3eb8aa0faeeac772558d2e6a399c390f53d09ff508210c01f7d03e7ef50727eec1891b4205100ff7a11b1352953f5c65957e0ca74cb75bd9e1ed49a73af5ec00687656c9aa1acf3436276ee7f7c54d9d6714002e1ab0}
\pessHexLine{efbc8b2ed95e958d1dba79b1adc3415e65f6a8b65b3bddd52ee7191e127680b6dec26f506bfa44ac9d2ff9ca7269a39fd3c6b9644b9b46a8bf8f95c707b6ce38cef124724573f284eb3e0b972dd9219afe3171c4add4d5dddc9eb4eda1b4da4edffe586a6d34626bf8006a2d6e7068afd7999dd13ebc6223cf4fd2ec36c3460749ee41f2b0ca5dcb92d6dafd83e20a3fe9ae7ca69df3a2f5f2adea2263c7ba5c}
\pessHexLine{3d20cdd7abb7bf5cbd74e12a1e2929128b48426f81b3feec22f2929da62fef776055f3228a63eb9a56751d04c3f933446b1fb2fccbcaedac12105ed52d1233094b60d86f8f79b4824664d2fa2ee5e75f1ef579fe227b0aa01e72fe2978fd9b24829e3a3e89b2d5212a66a653f6da9d1a257c540fdfb09030b8cbf269fcadee7e9546d7e8f38693f79bda458c5566214f0309c4cc00a4d516bb59d9f32de7765c}
\pessHexLine{9a57748f3d3ebbfcba1447ec4323dcf77f443687845d7ff1987f62efd8fd17c64d2c4c99cc72220db220476ed3a1122f51aac52eaf38e2f3e7f066428ef89e05efe81bc3e7c7443b8c49e1a50295b847509a4b8b0189138d3a40047041abf1f2623cb126e39837a30a5c8cdd71b3e6c8199468d34fa54851f71e2bb7624f5b911c77c97c9bdeea20a77d4b8304cd778948991897427bc427123ab854c30257b2}
\pessHexLine{caa95ca8a15e47021a71720490cf88982c21b5bb4fbf98c142d1274c8b4add8252bd900adba460f5fae5925ea93723a7d68fcd5365ed08756b8df4b57c61de74e33cb2ae411935339ba93dd9c8b8cc4c4fb5b93ea91ec67af8b0679df7eba0b957ff76efbbfa249e9e76ab4bef557bc60a40a9630979eba646556c60499d1e385be56c58a8131b440ebd0ec4010cd3ac8d1a65db26a93f319dc990f55c8a2fe6}
\pessHexLine{0ec6d4409d95edf6d561fa8be792b7f6d87b3bbd42e9d541edadbc5df2e10f7f12042b4a94000ce3f0f229e7cc98f6b38791713da345aaa0d4dc24306b9caf6389a636abfb025a23d1ce055c24a61758ef99ab2d02b33eb37155a925cdf3f6443bb6017c4c36593b02066df84cedca5d04cf782378007149c98d49759aa07df849eebbaddb353b17bb2b4b97322a9bd2700370dff974f9268876d369accb6e6c}
\pessHexLine{1cc92b1ba5c1aa5c1cec922efbf66095ef2526a4faf241c780ed989396b311eed459312289e03fc2f840a5d7c71f3e7cff17314cc8c7d6374e54d7b21cb7d39a9faf87b9d6786450a2311f97efcc6d40cc7505b107ef9a4b8ecf0564b8eb8d0dc8d645c71e2e924f3fb5fc24eb22e46138efb9b0b8912ff9f5fd01e2468e4517f915b33c389c6e940d9a1ada9bb37020df238e3bb545aa0cabe2ba33b6b7e753}
\pessHexLine{77756c3b5ba50c47bdb9aabd6cd661c34a37ce2ae355ba74d661c17c713571316df73b69f5e1008ebb699da8db738226132defa9258bf2a5b3be8ab537cfba2a317c0df61817deca3b69cd2b92c7faa13c736facc9b667d5de8703cf72e90086eec36e1edfe0cbbf03504b0304140000000800000021000b2d8037850b0000504b000040000000757073747265616d2f5175616e74756d416c672f436f6d706f}
\pessHexLine{6e656e74732f456e636f6465642f42697447617465732f5265616c697a6174696f6e2e6c65616edd5ccd72dbc811bee3293a950b9150b0e5c31eb4d156691d2571956c676d672f2985059243110908d0034016a3f229555b955b2a971c7dcd3e47de444f929ee919600604c02108facf075904667aba7bfae79b8f801e9d784fd3f5864737cb1c46331f9e3c7ef20dfc50ccd9150bd7015cc431c89b19709631}
\pessHexLine{7ecbe681f78ac52cccd81c8a64ce385cacc3d992c193e031c4d18c251983308339cb663c9ae2a828811cef2fa298c1d5b3a7972f5e5f06de45912f539e9d956bc11b16aebc93479eb74ae745cc3c6f5d4c511e44ab75ca731c172679b1ba886f82a7295e4a589267c165324be7a8d3d388cf8a28ef9ac359f03d6a1d5c859bb4c8831f8aa9dbf83f25511ef28d5a21f83e4af053f047ce16d15df03ccc7974d7}
\pessHexLine{5fcceb62318498e7d17c1e332d46cd0f71efdcbcd636611f17f49361dbdf4f866dbcf7e8e417de2fe1355ba10074661c2df228b98134815998a449340b6398ca9910cb50c83cefcd12831b62b65a61e48a1910cef20207622cb2f884b338cca35b06335a39c3db3ccd3243e29a63d4ce728fb39b28cb19cf0240a1304b932ce77823c25f7010e590cc8714f30ad5882121d9ec56ec0d84c91c6f8533cc8035e3}
\pessHexLine{ab28cbc4d46fe5145c245d6490f330c9a4a7d224de883b1107467b8a2baed6451e8a05c3f8641a6651e665ca195920132c09572cc3a465a6976bbe7dc5c238fa3b43dfa0854ae614133863d216cfbb0d7924afdcdf8439cbe00c7e8fff3f17fe7a0ff76481b8fa52fe46d78d492cb98d789aacd0661ca48607cf12741d7a89f47f5fd600b93310aed7f1e645ca5752b5f944993cf91bcb27e962429b4a613061}
\pessHexLine{6fe1fe5d34cf9728fd4598bff700ff8dd081373c5ce135db5c201b941a722c8e962542958b6aa7a5543fc853e53c9f444709ba0870a8f8ef0c7e87556ff404fea286ab41421bad4460ea0b863ffc401a0aa3cad41fd1eb290fd05090ebf870ae946c1c435af8702607e9f56aee339754c2a065cd51b72b64905dbe2da2db20dbac564ac56e1dab15f7935d9a760ed30d0a21576dadc0eec40a5192f314d6cb4d}
\pessHexLine{26443ec36e758757972166db32129f84184cd11b7ec16f688716450219861f13715393aa222253bac1f977ca0a9ae06c89ad113a6a897266cb30b961ced1811a795d5b467b10dc96c3a0b77e6a1f3b22cd3b70813057fb8182f83bf8b34ace97580043b192b6780c7f88e229e3f9d61d5103ae2d39ca9f56f0e3c086a81f0d199f2af62dc75bd67678d33b2823ea616e385217f5ca8fad1e963a747a59f8364d}
\pessHexLine{6ef1be4ea222130df6147ef32d2544867d7c6b6d339eb7d79fa56cc2991437566ea0a181ba3a913a8cf5d5ac98aea8d0d3f58e4aa3679a4ead7ca8679243d9db89f0294d1196221499dca4618cf07711d7da91d56fe40cd989500636a38e5e2557fc4c9bd3d7d82b741ffc688d779fe644ba1cdc9a2a17b9c545a0716aef26462e36d4b7fbd8e750770fb0e558557a10dd5adae5a055bea9970e8f4d4cbb76c3}
\pessHexLine{8c5ab21c8014beae1ed6d0a81e9d9cc09bad632264e5a9389c321c9b2ef0bca9ceba27ea700b5c1efde4092c003c2f52b71367609c03f7bf0df3105ea2348e75e8cd66cdde8bd31c7637e1c033a043f995187ba9af8a29d4e4eee9c80d67a629a0a70732fad548b776a8cef0556553b3b1b6ad71aa54f6e1a77f930a3062c25f618c0b8a2a4a563cfcf31ff2b6d1065b0ec3a5a2babc99c10f6249dd6bda048c}
\pessHexLine{4a53b53f0d8dfc26b13a9344f5c71cf9ce9c40b561246db54cc362ecc33b348ee92e640290b23fe92674277f2f3322d89e5193be952e3a611a765f5b7a2d0657d17979c76605369c50c51b820c6d7d4a8461cc163ae56111b1788e16090e51b12842011ce6097222662889dd6147135789cd94538c004e13528e682bb8bf12e25fc9a12a8e55848aebcd712ca660b47335a9698814b8570477033aa14d50efde}
\pessHexLine{efcbf8964688f896aaed0e60695ccfe0d58aea143e8766954795cef06bda8cc0049a28a2294c048346fac929e5d89a36b56d34c46bbbfcf6f4510efbdf7fd4c6633a51f6dc05a763fcf1a447da10c8db8f9b9213f92ccc704beeb0e7a3f20f1ffe1b8f813f7cf8999251b6dc126becef845d4dba4422ad405e6c081dd76947c924105acaf5d467ee1bf07d07808756a9b40db1bf2d9c7c85bdfee1a77f6d4bcf}
\pessHexLine{5992a55cb859f7cf6c99be1bd86386790e18885482d16995871a23940c929515b0e0e9aa5ca1a678617d9cd8765871d56494a99976501db7281752bcd3876b39944e23540fcf1bdb42dc30eea06371c956d662ce6f8e169f962d43447eba36d2b2e5eca53358035ca700bb361253c34b6b104cca7c75defb3a626ecdc67a5a08f8ec930170ae566e42c469c2267a0db2a06cc157e28b0ebc2f7c7ecba8f89e50}
\pessHexLine{a795e0128367be4ed153db8d37442819a3766ceee92f1e101d144c7fd9d7af294f76545141eab7b4edd18eb6ed2b0f76b56d7f381ea6b16d379331a6763f4a1f9e59ea0c42cb9815d841e5daf1d3980d7622aa63f781fc8ddbd2d6c29adb29c99d1ef5fe98deec0041ddde75c246651d94fe573d53068f7ff066f4d37c4fbd69fb6a8ad778b3bd219581998e8a98f6c34be61695f5db32db6dbb5ac45b9e6c92}
\pessHexLine{efed819e8e899d8e8d9c8e8c9b1c51d38058a811092916baa9164afad542410efcb3c9233ae09fdde8e700ece3847c8cc8de86402e00680f068210431f0a4206401bd8a1875ebe1406c2dcb2260a820c101c84b172270941da7fe12cc453bd92b5a7c6a2fdd8084944284ae2cb61239c9df185b11275a974ee14b287622506f09cc94e74d55e036557ad766753ee24275af4b7dbebb63103b012aa0236d312bc}
\pessHexLine{69e050bc442dcc6a17ca08512b57d484fcf8c9b8092766c28a105762c2e66954539e0ccb4c48df1d8d9a7068d65f0f33d1dccefd4a55cd4128dd6a6cc5a760262c953b0fcf562a0ec34d382e6e2fbd9b9d70affb5f014b5186d5b8dc942f81a430d43636f4981cc5f0386a4f1455597c482aed295d3b7708a662483c756434752c2cb51753310c3c6a06479aab68daec8aac2871d147652bbcc3d0900b16d2d1}
\pessHexLine{de8c890ea52a8af55c3caf972e24a829b10cba97718bb2c8082279366751c1a0957c7da615ffd0db350adda80f3d380b1aa5d66a1e47c2d5c88fc97074359396e78aec83bb7e00a3bce24082ecc33e1c972af1ec2f58b41f68af7a32283bac23d9bedb931e2ae82c7d5cc89591de92e76a358368296dc614808d700d3d4475179cea27410c0cb2a16ba778750c9b5ebccc16bd221896aa1f9271f2c3c3879fcd}
\pessHexLine{ef453405a30450f9c4e62a9fcf432b49ef7a6ba5c223175376e07a34577845031ae90ebd426feac8ed5995ae6d3c9416b2c169093faccb4eb84469a76e18bbe28f6bc2c0e51b9d3d8827cf45537307dd556de8bf748cf3ddd9089ebe33c3d054702542beb57494d99d88617671cd0afe57f13e210211946fa6067e145652cc8cc55d1daa63d1156b49d1a18daf16b654325756ea590b36682275a0bb7525acf0}
\pessHexLine{6f7becd83a850c9b22aa09e87f350d4a38e35edd7d4bd99df9d6917183e75c47d6d5dc00edef48d8ef4aece599665fd75e0fece969c353c6afdbf1e757f96008387727033e6dcdb15cd8fa8ae547f7a1c0e3bbde19508726d2e612ebe2c63066e0ac6edd9b1eb1f159744523425d1e06e8d0d234bbc9d4fd19084bcf5fd97e8b16957be1bcdd17e25495c029b03863f0d8377020e0f12c9ce5d0f2480289ae21}
\pessHexLine{2b195cca49a53ecaf0b673a6a1e7a87dcb4c6904875bbf61df42d722498ce83772429e3b2f66044a9bbf956901a9a5601bdaca37900ca9b5a5c875c37dafe31d1e389e7b1ddd81c8a0c3f0adb2b39b73da27770eca9cf39e38bd8fa36a9dd8b191b4768e9d15c6ca67b91df4fd53fd354df7bf22d0a19979422ddfccecd6cf37f3424db690a91336156d6c7740d591961be4ecf2bd0bca3c3038cfb6c4f58a99}
\pessHexLine{36e38f1576e730119550069bf1aa55482ff5754316f59a56355795595545aeab371d4958fbab873474ba99d0814b18f73a5c89f0d63d491dbab672d87845ac9c4e2da412e0d05c2b29861ce9d64a8c22775a8b862544bfb1a64d191b5a8d2bc9d79ec792b9fce1f2d772fe0f504b03041400000008000000210038118bc3f70300008f0a00003e000000757073747265616d2f5175616e74756d416c672f436f}
\pessHexLine{6d706f6e656e74732f456e636f6465642f42697447617465732f5265736f75726365732e6c65616edd564d8fdb3610bdeb574cd18b0dc8dcc51e7a70bb051cd7280ab84936f121c06221d0d2c82242910a4979a304b9a7bf22d7f66fed2fc99094fc91f5ee16ed2d17c3a2c89937efbd19ea6c92cc75d319b1a91c8cf2315c9c5ffc04576d814be40d839994105e5a3068d16cb160c92b94c82d16d0aa020dcc}
\pessHexLine{1a9e570817ec1ca4c85159046ea1409b1bb1a65d4281a3f7a59008cb3fe68be7af172c99b5aed2c64e77b96085bc4e26674952eba2959824a26eb471c009c255cb956beb99dcb0b9a66585ca59b650b92e08d033e17ee70e2df3bfaf1bcc93e46cf243f2232cdef3dc81e24e6c71926b6d0a410f08b66d42685d126287864bc0180bd654186c7cb4245911eac6885af8f384a3a9f81a1de45a392e940d5515c2}
\pessHexLine{3aa17659e04d0af3e72f56297055c04a97a59622d9a7b60c165b341de0964af000b80202d912849c2a238e0a18ca2070d6c11aa5561bcaa613577107f8be219a8583466bc9c0831ceaf1393fa0d1546b4bd11ba37569897f4bc15c80db979bd0ab8de1750ab7c255a03455b7d186fed713bf59942227051b248155de813690930e68263e951404920e2ab49605c914afd1920df050a95e1e52e74018a595afb3}
\pessHexLine{757c4d76b0844b68e5f59a844a5c65f080d4024bde4a37214ba02768472320a9e2bc5edd23123220701463afe26c10710aafd0ead6e4f8926884117b178193e37b223c66161333ac1bd78d617a99c0d139a6cba5d7e89af97cc0ac501b8957ed5ab814fab55ce9fd838b8eb8494801b1f54b12eb9aef0166c118598d357cfc8d3b4e40575d839fe063288fe2d3ca3322c1744b2a442e8655bff913c103188554}
\pessHexLine{5338c13f0c41a896b0f7c41e16ad196b0e3cc2dde7cfa728bc24f6294a4e7cdbb8f1979f7f0d612df52e5cdf3b929e222f7d18441a829d46b90b9e42e0fbe5f07c7cf49b77b14b57fa2daaf494d4df2eee2d77134d3adbd9cddb6c12aa0e6d5ad1cca33e8ae41dcc1add3a2b0a0cdd37b4aeecc8d9b9e486dc3a8c95e0d5c10ca1393d3959049c0d1dfe9f3d21794748601a0959c6a7e138bb1585abc67bf758}
\pessHexLine{da188c3d7ad444fd8952e7ad3de828b60824fcab9eea4334fe76511e5f0ce61d373a2dfb8e1be86b3a70aa1d47f5e7dabac1e2fb800f5bd8dcc2f513d9b25de01be07eb606c0defe15571b3c4813474f4d57dae8a9f61a1f87d26b7fb1c0dd97bf7d8c14b2144c29efbefce3817a108ce642469119b5d7fe18866beed408f161a26fe3adf3802f074b9fb8ecbcadfd95325c52358d63115ddc3d60d970f964fe}
\pessHexLine{50a6cb8ca69f8792dd27ffc8cb41aaefc7cf03bb7b3fff75df7e83438f8662bcbac3a97e84fdcf3e804b38df193d5ae54f2fa2a59913a5c277412d3295a1e25b35580b2ee3341f8a193d32987a0c91ec58731f852849e83b22fc3cf579f015504b0304140000000800000021008f026270760800001738000039000000757073747265616d2f5175616e74756d416c672f436f6d706f6e656e74732f456e636f}
\pessHexLine{6465642f42697447617465732f537761702e6c65616eed5bdd6ee33616bed753b0d81b1bb035932cd08bb433d84c265d14c864da192fb64090bab44c5b2c24d115e9386e3b40af16b3b7fb02ddcbed13ecfd3e4a9e640f49512425d9965d3be904938bc4960e0fcfcfc78f3f8779d20fced86c99d3692c5027eaa2e3a7c79fa2afe7637241f02c44a74982d44b8e72c2497e43c661f0862404733246f36c4c72}
\pessHexLine{743ac3514cd071f8142534221927087334263ccae908a4688604bc9fd084a08b2fcfce2fdf9e87c1e95cc42ce727655f6840701af49f0441cac6f38404014d672c17208033314f4f9369f8654685798cc132e7d51983c719c9040fcfb3888dc1ce339a47f3360dbe9e8fa8f82aa72915f48618f95758c4091d85176c4aa3f0fc8739bd09bfa059f886092c6a52031c0910bb64797a394fdb1bf9828abf823a1e}
\pessHexLine{bec09c463bb493bfdfce4814044ffa9f047f4285401f5c427c81673c080631e568c2a2b9cc998e2ea232a17d722bbb83a7a325fa6e6d87a6bfef4295234ec05d9605418653c20100c4b1179e326895cee6028fa0af0661ab35086e704e95dc4f2fb1c0e8040d9633f20efd44a40ccda6f0e405cd70bebcc023929c9ba752f89d6ddc99c54b88204e90c414787f81976c2e90d1122ee858c45dd461398e12c241}
\pessHexLine{ecb5faf40a0c49ba8e1524bba139cb52701f840a71c09e20f92c27907cf0e59d0c771f0de29c90fed9e5eb818a35621324164cf729a34a218008e235261325a0421820f8e9246422f4d0824e6c384a7bbb5a2c96726f0a31f919fcc809bafbe7bf7563f5b58b4e94f405e5308a0d22ac2a74f20cde5f21f3268c3226906381ed05e47a15392da2a43b9724e4cb34751a741b5a346a46d73a660074d29f823c9a}
\pessHexLine{e56c9ae314a099abe8cc645ad7c6ef2bdde27011fc1b300c20ada00ea0bf29cba98853e95f984aa418402083b750b002fa3acc65280af754524a709ad69d120ecdd1eaea607dc11219084e52e8814608ab91a47006942a2cfccc70f7c2f55690d9e162a5466bffb9feebbbcea1630dc6766e0ec019f0a0af06d1a806909ce084fe083a000f80162f241a20094953ac7c1e1ae1fb0249f8c65867742a21a47d2f}
\pessHexLine{105b0740733890433eae1a99c9554dfcd01bf757c0ce23b7676e77dde664292b6a097b09e188449118c588325900cbcd63d9a6eaef5464843f60a2764a5191965d13e561b4659f3ae6a74de31d5220e679c6151f00574d61a62c966c323b63390532bd0053d1f23320ad1d4e8918ca7787c843e7165e4b82302951a2d0e3a668a1db2e7a56a892e2b712ada3a50c20ac91c0a56489ae8c8a9e9d5c7b7512aa3c}
\pessHexLine{ea213a1e921fae4155be405772c22ac3c02643008cfc9411d7ae95935fa316ade25e3a88802bb90dea2dfafcb3e7c5433776f2a98cdbd640d226fa38d28a5700c972c6a19164fd6b05252746074052028a974752b349946bcbad9138f6249cd42f8f6432639c4d89eb5893b2e5b1efce7a80c4f886a0d864c1aa0653dce1a56d5751016abb8565065a8d5bc7ee5aac9523ba532570622d555d76ecd723f4edb7}
\pessHexLine{9e09ddf53668036a51b39d1d79bd1d35277db37b6d86a50abb13db233fb8b2ef8e3b00c1536b4b3b3f2bf89139d67df5b421c59fa39e3161cf7c302b36fcdc8c7f8ef0022fd12467a95a88c9d95ddbca57b1011be93303196035f165a4c60d46660f24e1c8beb65a7d71d39dd742e9709a589d0d6dea5454be6fcd465e8b879ddbcaf8fb51d8acc3192256871bfbfd98e16cb4076c02ab7f8a2296899c2589dc}
\pessHexLine{066cda765bd9b7fe06bc7881da4e5385fc8566b5e29bc54889b28abc016dad41336ef7bed5177eccaa2b7b6031d731dfea55c702559d1609159d851ab787cd4708fbb1d81c379cd6d042391a53fe3da3b005526486338b3e497f8b98648ae18c05381b07232662bdb32910863024c75724626c80acf6440e2d36c070085a5e16ed5742b21d3bfe41b0e96b77f8b4d641230b1f9ab7f5c8b97bff0b92a70bbd02}
\pessHexLine{4deaa4e1eefdfba6143560d0435fa1a201f2365e77fff857295662dc49bd4db1b2c44c05546ad38f62f9db9f1d1a6ced294e0853920ee1adf90ad43b948f329a6887593e9ce084936b0458359a73bd44505fd18202d2f349827eb6bf41e67fff2d162b77bffea79ae29e4ffcbd0a89dffdfadb66055e8b8ac2560a365950a78372ad239f61aa363f30cfd85d79426089a7e792bf5cc9f05fa3d5c33921d954c4}
\pessHexLine{8f6172e9ec3014fc016098da727ca8c3036b9f3ffbcb9d262c5fb74a56c6d0376a84b44cd0edab7922e82ca11115cb219fa78f22570749560a712ec9ca8b5b3784c041169fee318b6ae3b14522e582f2632e77ca6535747b4fa7626898a234939a15fb54d52adb65b758ff7d4cf04e096e889ec9717be26daed1e1dfb1f1f22a771f7612efab46b8cd54bccdcea85569b1618cafc8ac2d327ed8696d51ce3c70}
\pessHexLine{46065edcb72986aa143514447d532ba5d1c7340a5717611b69a85e775b99c0b6296c2a08d607ca1efad957b9f7c0605e5b216e3f9334e1d8ab1b7f44f1878be215f4d4daaf7647976b56adb6c6e1cc79a6deb1127fe55976f1f8c30662ad9a613483876556b70441db335a590b291a39bd560b2257f5ce7ba8f104ac5e1f09bc63375d232996c88d25891e2acfa71d0fb49aea1be5c3da5dd1769733d4c173e0}
\pessHexLine{22917298d6454f1e4023062ff205e5a4825ab744bf19b2f6a2c7a3c1aba976de2358e9a48257214b066e8595249c34959fe7995cb2a1d516560a55ce99ef96c5bf75286fda725a64acb9865255ea5f75d9b64b8f3f1b47d7813adee8eb68392c8ec44deb934ac63fffecb9d26025abf71d9a64ea1731ac94e63ad3a1adf2e7bbd1cccaab3bbbd18cc75a9b79c6b907f46888a64cda83338d833145344df7e41e}
\pessHexLine{8e6976189b6bae14edaa672db9c8f87f24b58726355382fd3d215e13e6fa4acf04b8d5960067cb923f1731e3b2329a93e2fa80a059a4abfefecd0029c237d3e3ca8b518fe40ac0835ec1ba477a5e778feb7eb72d7ef95b6f8fab37a908ccefee7f5ec177fdd0fddf2df9f0ff504b030414000000080000002100faf8ee18f80800003e25000042000000757073747265616d2f5175616e74756d416c672f436f}
\pessHexLine{6d706f6e656e74732f456e636f6465642f42697447617465732f57697265506c6163656d656e742e6c65616eed5acd8e1bb911bef75354b01735a0692fe6908310edeed8995d18186cd6f62ce6604c04aa9bd274d26aca247b7eb00810204090dcf60df6ba79ad799214abc86e5223c9926107c1c21e60466293c5e2575ffdb0dacf4eb2176afda0ebe58d855199c3e997a7bf87575d252fa4581770d634400f}
\pessHexLine{0d6869a4be955591bd968d144656d0b595d470b616e58d84d3e24b68ea52b6468230504953ea7a8eb3ea162c3e5fd48d848b972fcebf7f735e64679dbd51da4cfabde0528a5576f22ccb56aaea1a9965f56aadb405812abcea446bbbd559b32c5e281c6e656b4d71de96aa42859ed7f63b61a529beed9ae68746947285cf3f60fd7361ea72c7ba1f6ddd14dfd6ed0fea0e17b4423fb8d926cb9e9dfc2efb02dc}
\pessHexLine{d6d00a5bdf4a580715f0e855572204f30710a5ed440377b596502aa52b94817b66d9590bf27e8dc8d516e6f55f64696bd5825ac0fae601d5c135737cb256a6760f1cb056ea55dd4a43b096789e0687b2b953075688a4681174b4d8a2964d054badba75dd2ec1aaa5c415ba8073341818d5e95292705cb7d60a6d8b73322d45e5256bb4398255d16aa17139e95fc0253e96f7b5b1eec9705cd92e512fb7b8cdac}
\pessHexLine{16ad71401ad4279c1e77596ab14229f68654ecdaf246b44bdc59de3a9b90ee0b87e502e7c98208d1e227832493b13dbcf1d0761b66cf5ad53a503a2be6c838c38066d9add0358dfcf4864f7ec9279ac0e5c35afe6d783ef2c84c80ed7c21e6b2a1eddc6979710e231b966f9bc5b273c78e13782d9107f23e3117e2ee56c554702cc129b51ef8d0538068d3b3a30084a5920b1a261ac2c87d34a80d52d49bb6b8}
\pessHexLine{ab2b84f9f1dfffa041d6970773986480ff46afbab93343bc202f5e92b66e5d789eacf5cf275314318a5ca198d7cb73248b68cfdf75f5ed8650f3b05a15440ade7944930aa1b5ba7ba1daa5063e811fd772d1c0c8e97d9ae779b470ff9e89a21e7e47d69e8dc8b488f83718a8e43d92b379203a2a8c7528bc815bd1741214472ec7bf2a7500c4bf91ab95182c3073f28eb40223d138e6e09a3dc640ba31859e4a}
\pessHexLine{ee4d3970c11f3052d8006d921778ae02a9669f0fca92e01c01bf754f61ea51a605c97c9ad8cf9b4c91af3857dfc1db7eeb31b0f508ee9958af9b87ad43bb2de860bc46b11c163084b597778a6d3b3a8e6c7c82011bc3a3c9a9f31ca630f3a7603ddd2456f30065693271654c1b794ed3ea41d07596ad757d8b3e0ece69adb26288143ffd51581182108c6418df1e57dc644f1bd55ae5f880219462c29b4e5378}
\pessHexLine{c004148414f441068ad04eb15bf7f39e3a369f442d9ed73b84c2e32fbf6e0ccdead64f1e83d3eef197ffb0079edf5b8971dd2701b4698d505048135585d6302e9729ef6bb6d338898c8754b64a73fea4e059ebb243269a87d68afb240a9eb1a0a3e360ef57df0b9bf31f06a05ec05c618183633ce50fa93897e4c26e0805cd19f3123c37791ae00924af661c30ce19abbb128b0b4e7243ea5c68b5c251235798}
\pessHexLine{e1ea72c8da585a957f450830164997b6a33aa207402dbe0bd347fdc2494870eee03e6b45de7064908af3d4041efff577348d23349ffbd8c8ec5dd18f794291c03c75d03e1c1d9b6afa6510f279d866408837ccc35613480a89cd308a959344a903bed3fe330e73f585637bc3709838f3ba84208a746bad56ac117da7c07124a045ef7f2462d1b5f27ea81c694ccdad40030f84d58b06e91a14c71839449164a1}
\pessHexLine{8fc7c72974242d0653a3eafdf630fdea13da3e4e0d61c73c7fc2424a12fbd3c4f6f16b5a473546ea4491fbf45a87722fc4e124b26da793fb3bc4dd27846ae4c2f2050e0c563111b5f8dc2963f809468002894323062f4302630f0ebf8d94194385217c26dfcd6803f7aba8cd85dd18a78de9c1357486606725486b7709402e6eaaccf1f2f0cdb92c8937490b1bf7246c19b17bf7b6587aba5b0cfa48c40def2e}
\pessHexLine{5fcf5c52db8d55a2e875efee3d979fd8876abf61ef1b11399e4fdbc463afcd1e32782030ef8c2307c0ccf9f160a4481109872d09751a6b139d771b623b300b53a3e26f83a8ce0f8f28cbe0b01aee7a3023a3b5ab9c0b2a0443c54e9e5e087696e2715940bd03beacbbeb2fa792be34704505e6e64a6209897500150aae1872aed4dfabc33d318a30517570c5372b56e64fbbebc62458fac4cfaaef599424f10f}
\pessHexLine{aa303e20f38ed222dacf1c74cd93abe6de9c1c5f4d37e5fae903703c39ff0409df27d8f749639bec57124f7cd03186e8720842efc53ce4d47c5bbedc74a231ec75ae45f33f4b871472c9ff1d633d75dd44aee1a7618896e5c9ddf71366c8389c44699a5a222e7e7a8df3cfc9f47332fd9c4ca3647a468d3ddfc4c68cb1c42b33cd3d0919b4cf23f21de64eeea2bb3578f3774d917ddd3e9f4a6724feff369f66}
\pessHexLine{d1cdc735ee2630d34ad959b1b57dee0526ea1db0cafa0e37efe56a91893749bf71412d9e29f4326900ef567cf7090d8ad09e1ad639e447a350b7a4668f408fa0f4796ae37ad7770f060d48046fefbd89a2044b7d4d66e5deefa4eff407274df5e359517b22bd69d2e3b4df9ae2f2a491ca5ef0f8cf9fd38d30a6c46e5cba56f9995e6eb923bf5781fe7e4bf2aac837af8698811e6d5f727c76d105b5e4edd54a}
\pessHexLine{2e45808bf14ce14a8db989f913b8d2decf166d53d6ec812bd9e870b8deabc04781cb2939906b1c21771dc0640d2a6e3bbac6eef1bc4f6acc50531e5c516e36493e82e76dba5ed2e37391d61f3a60e0ef317139bd2be47f32953782909be50de8951d537176edd4677db390a7f82b17d5fe951f491ffab974bd33789751a67ff7e77bdceeced75fe086f7bca27159c651b86ecbba8abbbde72e715d5102d8dfef}
\pessHexLine{e5c8cc332769e6986ecd1938fb82b58a9abc21ef3b8297c250232b762b2ff02b38853f83af5cfa7df3ece05edc14b63684f7df0efbf750a8d9607f7ac18c651e7f2545c6fe19e7b0f0ed652885b814f5527abeb114feeaa5f0972085bf6d48896285b0031430c08b934c373721ca5df9f62707ada89d3fc39f1ea7f8d5e8cce11add21fbb297dca909368c8ffc04f11ef0f3d83911d08806219830cf83ddb3be}
\pessHexLine{4bcbf5d7412ddaabcd7773a1bbcada46de43fc3ef1ef59c29b5bace95cef9aeb35d32152b57b99fbe485897f9f4beef2cd5b67896b08d5dbe038b3e5316f4c7e0b5e14924b143c524f1a246d216c142ea74927e6b7e37caee990c9b6a25f07fd5793ff02504b0304140000000800000021004cfe861afb1f00002d21010045000000757073747265616d2f5175616e74756d416c672f436f6d706f6e656e7473}
\pessHexLine{2f456e636f6465642f42697447617465732f576f72642f436f6e7374616e74586f722e6c65616eed3ddb8ee3c875effc8a0a16b05b865a6b6c803cf4ba179ee99d890758cfd8bb637b81415b664ba5166d8ad49254b7da5e037932ec3c06797710e421f982bce753e64b72cea90babc8629192a8becc70163bd32d917539b73af7faf434b848d7775974bd2cd8c96cc43efbf167ffc47eb999f3af78b89eb067}
\pessHexLine{71cce8cb9c653ce7d90d9f4f82af79ccc39ccfd92699f38c3d5b87b325679f4d7ecce268c6939cb33067739ecfb2e80a9e8a1256c0f78b28e6ecab57172f5e7ff362123cdb14cb34cbcff45cec2d0f57c1e9a741b04ae79b980741b45aa759c14258c22f3761526c56cfe2ebc9450a1f273c29f2c98b6496ce6141cfa3e29fc382e793e7611ecdf6780ffffe66cdf779f53769369f7c9b66dd5fbd88b2d9262a}
\pessHexLine{f69deb224d8a2c8d632ea60d3e3dfd87e013269f3dbd8547d836cdd8d51d0bd92c0e73804818b3599ae4054c12046f9751ce048859b1c9929c9093f3825d4580e57401ef2da22de0ed0aa099b338bce231e0b048719059c60bcebe1db38bd76fde8e0398e86dba58a471c4ae618980ff1c16ced8ab824572e06598c1586a7e16a7e1fcd34d82ffb07c932dc2195006ec23cca262b9e24534633301a0fc73b6ce}
\pessHexLine{d2eb2c5ce56358df0ade862ff382afe1f73099b37994f159017419c6d11fc3224a137c215de4301827b85e6da2b8608b2c5d89b5842b22c382e3928c0513d9e530188c1104093c96af7161255ee053d83ce06653845731c2abf6b0440160cbf81051160437b03b7aed4f5f8645c8ced8dbbb35ff33fb13c757a2e41a3e791e256176f71502fb85fa141f86a76ea379b184475e87c59fcba14ed6cb3b815be421}
\pessHexLine{c0dd57e15dba29981a7342af8dd8499a85b398e7f0d81bfae9e7b0ca78848473ca5e2573e058c27a03159c8ad9eb94346100b4395fe80fde245c0d77a2d17dc65e02fb9f7cc67ecbc47a46f0d157007476825fc8359e9d078c9de0c79374f132618b4d82eb906f8b159c7f811f8d26027ff03cbca19e83eff4b26ec27802cc52001ef03bfc5d6ef699bd23b5c42508abb00096804501e7011062402e10c83acd}
\pessHexLine{23415520e48a30bb16d0a18dc77cb50a1d5b9fc63cb92e96534490170862030ed8a98f461331147bffb7ff9220383b07b6861773101d217b577ff9926d72403d8d4dd094ab11308345d137306f8c637582b77a638d6f748777237c12903cebc361f39a865100e1db10048120209a608adb82bf5e25bf4746bde18256a6f01fed0ca69184c4a641f0d37708d14b2616bde2abe98e342d165c81a0da087efcfeaf}
\pessHexLine{7f659efdb0f77ff97709681f5cd9392bb20db7e8c049068adee934b85da67022f31b9edd196234dd64209e706d4a50a370e44286e12af090d1e46ef2392c08a59ada6f29f6b4e8411ea747b47c132475bb04c11b0888486a9a4a3aa3738c7df209fb5532d3075c091f3cd15046e3b6be25c90d322a11788fef94ec3ac58115d74a21e6115c30e885fc8cce57762299dcb9fa914d953ec9a6d409132024e1bc24}
\pessHexLine{bd021dc8603035c864abd635b912a420c5d90b227ad0c410351b5891d8af01b2339267025e24c4f29a04abc240caafc341211ea981580e5b1372e74ace74918836fd57e790d4ff76895b9fa5b07c385a010035f030fedd268c7386079ea21e82a40f3edb9f6fe2225a83a21b1577d37cb3ea0b541d608514529285b990d10457b217103709a86ff3da46e19b6b9ef00c752bee955de7a01cd247f00afcb421c5}
\pessHexLine{487d06bb2c96f0c5f72c896224eb6c11d3aff83a913a98152083502acbd51356d304d8fa1d0974d8f514febfc4431a9e7bffafff693ef82e5a8e51339a84f33988edd54a0b3f0bd578c8272969adc83237a04d7b903c4bd2e2b1e0b9ba161bd53ffe80f0e8c59c3233da91578827abf813d0f7e2f028f8732ce7834721d8e1fc549c3ac28283133a2474e6ce2359989761a2f50f545c5ce7f42fe470879fd4bf}
\pessHexLine{4a2218e34e1ae30c4cbc942c5084f86485261253869332b40095d22014c7b946b1dc241dfeda2a536fb7d38b80d9374a350b05d6d285c5072e687c03b6700fa0209bf4fd5ffe4dfc606f0dcd6da1d474dcc64ba460a566e668da970a1ba8a084e4ade003244cbe2513dcb53b49dd9d37a9c8bc6e5f366c1295ad2d32827c7382dc170b4be14ea96155dd6bb288a335bb1bb16d501740b8d629ff6e1aedb8f476}
\pessHexLine{b153c57a05f85a9834c04f3eee550cb41882fdf32d101dfc98dd5afa158e35aec9a771c3ac635a538d94104004e9cbbe049b1e04e1badd53ce81416d2d55dad2f8dc899b08b6daafa05d490c35904d2185ad45ec39689b807cd24351bc91ba89e3e46817258130d06824b0c8e651fefb14a4a2705e89eff00572d48028d50252d0a086ad1b13a418095213acd86ca98c0ee535f1c0526fe00c8cdf7fa1b5e3d4}
\pessHexLine{63b143b487c54a8025251234f4e1d92fd5db55c8d35bb0c6ad6469c51f758125863ff13384dac776d49183d40b274d136e4b3e3a02a1d63504738d40173f6a38b989e1c8ad71299f40d6c603bbfcadcea9489e443bd3743135d1726ddacba55dcae41f03fdf8f9651b9fc07e4ed1238c6031f503e9bfe00041f453042eae908851667f0b531c851b5a3d438f911b9cc7889b0f9c8f76e100c7f151391e2fe553}
\pessHexLine{5d04981c5f2ca4dd47c84aa86f2f1d87b5393c0c3835c76d3113dac59f70739e69d582fc95a3ba8f503e2ee67b2b679518404a498b25cfc6e21ff6fe6fff21bc899a4a984512f4d468721b659c9ead1d5bf88d9cb24a32b567495fd8597a9e38c7d9b2dffe96cdf92c9a730102a478f9f6687f8169191feea55e960275c9c3795da22ec19c644bfc58ba94e991d2bf2c303929c228b6dec0d15e8365cec11810}
\pessHexLine{43bfffebdfc4f0e55b093db0abec9e2dc3e49a3b31ac20aabfa40768c596f24a0a5c457bc5cfb4fa6a0d50411bee46ab38256a77442fc1e44c8073a4e6bbba9bcec036cc05fc14e4cec9032c9ef8bfff65f9e62a17abd0338bc3cac453a34e7669bd547aa771a5e240cb79bc289f12d463e0f3b25c49cbb416a0ca110581989cdc8c48cf8016e01bdfdf6aee69db361ce1c8ffd384b3da9cde7556e513e18c00}
\pessHexLine{560136eeb90a0618e06702d54418209504e6cfd96b3ec9ef40aa2f2d4c9714b222d652e4449cf593cfbf50f892e38ee939a960bc08674b235047918df4fa1a2309572248304b3318689d2624ceb542cdede080dbae2bcf88836dba277c0cb4a90d1e09e10d19eea83308e2c2975a4ff4ee0ac34963bcb27472a8889e8d2bb4959b28d73365405246330a6ee7a421fca8614d300516c05902c378c5dfc7348cb2}
\pessHexLine{5c97b5e1dba28b8b30ceb92550e48eaedade952733fef95e0ea30d1af121452ee13311ab7d898f4c781cad80ec115e275d379ec16ae479e2d939c9830bd38fbc96f94bb9b41b32901e982f01ffe77870a11490045331ae5d8220bd12c9502855c55b20570f75318bf7d5d00db1554b54bcd1cf1ac202003176333d890335be4f0ce8673ab3bffdcad6e3d3c621e08b70bd06ebb46e736a3c95a07d09c7d72fd4}
\pessHexLine{c7a42716592a4ca725fe5d971a2210884a957e4050b2706303a5adc23571118d4246e8fbbfff37416ebaa47f8076dffffd7f02a58e1164efc615c8347a072bf0289314847e26d5cf1d8e693a88d5984ad656a9801eba73d83a539124d5438cfb8427375196262b4edf4b2ff7e45552f00c5057501e962223dbc93ef95a2d42cdaaf6e1f0f0d7fce85577333317d240a2fa78349d9ca67b5b8105c942ecdddade}
\pessHexLine{b939c9687fdffe970d996ae41edf34653cb845d06fa222e1f92343e47e2894e83116e2200897c491687413f84e18ac0cacd2502a7928325f5165a07c8d27089c70df9e960e2d81c9d2890520bc89d24d0e320e966960d615eaf815bd784f4928edf1cb4cecaf299657d96ae2a6e0e67d3ef1209e89ace61818475f0381f194e8c30e891d02be878afaf9f75d9353e2f1a773f0d8b4b9d3f1d3389a47761de308}
\pessHexLine{6aa74cef4164d1eba62eff30a9d8792489791fffc1b4238a3b1d4fad88f6b1c4a147d5a9f398eac5d229f7f551db3bcde8ddd1ea2907eaddf611063e70f06d982114754ca9eda4372c7d619c68eb488a02b4904eb42f409adb6e81a34d6f0a49792d32b9528f51a6f6f2a1d96586f2a8a42c71acf05202bf561c98d26b49a9d9a61fa413cbee10cfda39b5fde9f82b5b18b82faf658507cf7ddee3ea3a54f0c3}
\pessHexLine{0667e74de8d9a344982567dd22b8665867078967061c9a24422d4fc8101463f7eaccd21557d290944853f541e05abbdf9ed1194d0a525571a49c9d1c3e2ac1782089fde4732153e4e006ab791daaea3504f1348c6375dc6bbb6181c52bea378c8ec09a452507a80fc84a2a971246dbf0568941e34deb6ebac372666bfcda096c4edc76a1c8bde8d14789ed74d881fe30551091f795853ac3048cf3745f0cba71}
\pessHexLine{67291bc7c36067dc7597290f80c1600f39a2aa95be816940936b2b59a2b20399bd2213a1cd5a1491fd6ceae422e9e97772dcdf612433e75629969cefdb5a0d932addf269d387aa034b39893af94b355c7ed176984b5aeaaf5ccac635d64ce81a364738db5e7e5952e5f675e55e24fb91a27d5d4f092df7e556d3be8026625640ab0a0d7ba323a36ec4c986f879182576992ff1a4afb2b761516585ef94806f6d}
\pessHexLine{a2a91eb29f2cc29ed0bb07c455ea930df72e15ca0d139922da5b456dbb3bdc358f1d18b423560764c269bc470da607d18a39fd482a7934494b39f16dbddccb83c2adbbe4eb4961b30769882763d58c72158b1a85676d481cb3979b84323327d803630ac79d51654b92b45a68db826e59749e6c56572082d345a05b4fc86e318e842c0fea5d059b03f6bb9590f6caeecd94b2930468acf6f4d080b7ee7320035f}
\pessHexLine{256a2fa240463dcb40a76a2ad388f65344bb0ea1fb156911f57c4a5a7497006b7f1ab0873d1c29944f8f299a89a21b88ccba9657606f5bd5a5d5d626f2cd51358d68affac9c6958f3dd26c1cb8d73a7eb2f594e36a0319dbe3cba8d0124f2a0ba935e35d155dfa73bdd5ebd8260c65d02a2c664bdc4d4314a5996faa919427c1334f306863f1d8619cde2daea3e6919ffce007b5644167c4c74e54ef2a6f6b29}
\pessHexLine{eb15b67691994f22f9255153aa7b3599bd9ec85eb655135400dcaeca34aa54290860f41852df2bc012352122237ccc9ea780639003a2ece7234b8df740a6922bdfe2c92e734a643649de219dc42f553d29254f48c83eb6ec95e3c8517f9a4be34c4749f3f739153fd6847fd9de92848bc2ee2afc03cfdb3d3121d8dba7e9ba13dbc2a1865214972c1f9ad29c4f8e6b4b0ed2230a316e680452e6f766806cad40}
\pessHexLine{e7aeda43995156511d1e8dd22fd9a62c4636134c041744d439d4a7e34723bb38b993458080ad1567233edbdfad24b49405c1eaddb146a3d92a8366501f083e07506cf5b35e7b5c27803e35b661c749c2f6064e6b69b05d3d220a9d8ef4dd4359d997c2bd5b526fbf11506f76f761413299dc3d50ec93a6d82ee268a79cf46eb3975555752ba3a1b44a34ea74155635d3b1df816cd5587d58493287c60a76abf7}
\pessHexLine{3a10034346cc7e193126fdee742ab457a3e50d5ca90a7e5a30fad18566f64285e770add4050d876c1be8effda83508fd11a9887b8b84ee65806da2a195aa07c5f148345df659aa105e7f34dd3845b332e914654752294f9bd5c9fedcd5ddeb2007a7f5b19cd63b502a7339b1f7715fdf5fbda65cbbaedadc3ba1b3b6f7bdca3bdb4e1a67a1679b4f7e28f9d4276a5d58e10d07bacc530c43cda1d13b0f60596d}
\pessHexLine{e270472935242c3c78c2c2a132eb1e1218841cd2f4717ee001d8310ca23ce4fb651ad4ea6cbb64ee7831502f0672a544f46315f8aa750f75f15941938329d27d8e3a6a7f5ba61afb7667d5f035ee7fffcae0034e52d6e424ab15111b01a2bdcb898f2b4bea15c8f8fdafb1a8b416f4ecb55af9c26135caea57e3146ca8617697beb68928510aeb4b48783279afb553a81f19749c04916da7d22fb396b75522f8}
\pessHexLine{a3eefbd5f81eee2c57c5dc177502ae517649f4fbd3761b55574bbd3f24daee8faa0fb6203f58fa0edacf3b55ecaec63bcd674b4ef747e7ddcadfdf2e332e427a22de80e5b78e4bc028259bfd062bdfcd0a3095de9df3621ce017e85c2a33bc67e8dbc17b7554aef71f92f4363915b950bffb23cfd20b55454fcf16b7d18ccb7902d73cb398876055b867a2b769aafad0012e03467ebbdca8d65be52e7170bec2}
\pessHexLine{02376deaa1017dba498cbb813ec74b4d613178e91b5d965a99055627f6252e3c951786f1c502bdb9b2a42ec3b1f2829b7e8da052a72ea84c62515d2f5eca0e63cec71dce91c3e07aeb6318bbd8cffc6c6da5192dfc5a5181248643bf3ba435c1d855ce67e1c8318c0192bec66098efc455b6df11b674ef5061aa728daebb2f504a9d52e2c1559ccefe40a2caba792bec720dba62ab8f9da7ba652f74bcf33d0e}
\pessHexLine{8b9fd7fb7d344a3217d0bb14c1b30a85f8322250d68afbe4f571d8a14388b5de5a2ac4c74a24f79e5ee1e0d43e6866e4ac84356ef474108db3fed55a9f9d5ff1b1d2c84e391bc7c5efdb3a169564d0bd5d51d35b38e9c0b6f8ac951aad613f6e5dec78e177a7006e0c42b7138b975c1a62f175eeee6bbede934e8ecb48de3c941d0f583747e9a6d4033f0dfcb4273f354ae903b25bda16d6bc28a3fcbdc21d84}
\pessHexLine{77b25c30a24c31eef84e9835a2f920f1c94fdfa107eb92b9f945a9d0ce7e58835f40fa05dce2b177f3c3e8c9f58fdaff58d65a77a85b36e33265357075c1b220b8546eb0b34bcc412fd5b415c6b7e15d5ef6e8290c979edd446f1ce0b5ee6b0e7f25487f950bf67e98b39f85ab15d1038fae978547780f94e8eaf676ac23d924b61f39faf9d5e947120fd9f0b2639fb4d41d5d8284c3e675584c569b98eef395}
\pessHexLine{04f726e17e498637396711e809fc06656c01a2943383c8248905398f419b40dda0c1b70c84b6cea21b32b8fcd28f66827fbe3b0ad9c57c014a0f12ffc7280271f71d0e5fd9d4205c1b374d0b029067e9a8dec16c976510fcfb59473d9fd0b91ae4a3751cc96b4cf54f58595b97bcc411a5fc253e4860ca39c7cba4fc0c110043a0fd898345b193215aa5eec001078bde8e84be2f91f746e18751b7226da308bd}
\pessHexLine{74ea9e78bcbae2da67bb189d3a40eed76f8aa509681bef686e790a51cf14793ec116a7e11a19c4ace36e3f002c8bd84c736b40b8a46abf3c191b4daf2e2b3ea592e745b8d0d6e3c54c1c33dc23f83abae14208082dacd6d4ca659d4df5ab2ff0cd0beca33b6857562ca909420f61f2bad43117e9ca858cbdbb981adef1b1338662eadc409a4a5f42bf74945f2429f10780b916d121df2c2c624dbc2ac27153fa}
\pessHexLine{0f58f86db6e1f439fd461d8e82165d4c2c44cc3990a74a79463b7eeca81838c828f0aa3f653eb5817f9a5a51a3a3c4c110c83ea3010b00a4ac76f5ee69eed543df889a00cf544a9a5b630bc54b7d605bc8c611a25a6ec995c2c6a7f8111c49636071d1f6e6b23e4c7de5e2c7ef2bff920ab8b98273cc7a1dd4ba9b288c6bbce1686f8c3d624cd3585c2fd19cb2a0a8318c634986444b25158901908b2b88d61a}
\pessHexLine{907022a1b2d0d65a58fa9b2acd83cb735ecce53de8695db5935ee44e2bf2a3cdd02f27577784c291f51cbd2e368b2d39c7f4376d96bea9ec95be3c3bd74c81ba0b7db6a4bf6181341ffda2e663efe8cbcb91d5144e635fb778db2ad68351c47be5c416798ac7ad7c08f9e672569470289d3a001ddae7986ceb703e97b6b56e2e275b29cbd1f42d09cff5b8e115fc8f8dec5ca3bb56d9a0b0fc302fcd17433d49}
\pessHexLine{6e789cae39e627a13e53e9167e1698aea430136a0f6a3865fa45d30d0d4eed064127d4b741b3d1acfb35cfd34d36e3bfc06688e2e684131157072e9a7c2703e99eb83b6c7a42544d1c3faa77c4ed551ff25b2b12b979d9d3777f0d496b43826e0834d4e66c432c44c378852f9b7aac43a9bef4e39fbbd4856b3e9dadb708c34bdb2567791c66087ce4e79a13cee16a1807730af3c1d1bac8d21509010e2417db}
\pessHexLine{63aa993ab0b82680c13dd1ec9ed887113b7b2cea2cd8cbfcdd3d16e5025adc137219f5225e93f74d82c2c236d3f9e56339b797e0500f413bff01d701a73f30037e898b1838f021399050f0a02c2856d01b0f2a9a7a2c4ce8baacd7ca4db1b9c695bd6775f718b4d10f2addd3ee9cf696aa2f44d58cd3955b29f27778713db2d7a2a3c187dba70fb763039efbf2e45acbd9d59f6b06e325318edb9cbc4d5de264}
\pessHexLine{def25e02af5e9138242e3f60e2726749e54a606ecd5bf636b01b322e8f9871794fa2ab43dea5a3c4f6b16433b369d5a1aeea6787a0d3de41a79363469dcaf2e3bdc24f3e736147979c273266051e42bb2d96d5cc7871a02b2de890b563ab878387ac837dbebfececd34fb6ff2a8ee02dab1aab7bfacc044398d1d470adb4d1cacdcfd7d9b3ec5a68ad4a45f1e53b1d31316707a6ede47fdb936b07b7da2361db}
\pessHexLine{16e7dabdf16d2717dbae8cdbe4687bda9c3bdb64393a536e227edb506eab53cb7396c2a231a9966f45648fb8791b786b71abd7860eb5fd274656b8b672d50f94cef1ee728c17ed7c41add3be17e9a0674ce42c6c8dfb833ca0ee299709e72c43d76e2bfc8094f22e7df46a3d28d485a62fe3b02878820481642bca1f841be63ae3325b4676785174ae2b8b91e08d6346f7093213611b52d287fa2e7503d6598d}
\pessHexLine{a01d8daa9a89468dd3d4adc24de5c7a32b7d74dd036329106e1db95ebd5d3086be52477a77bd3b969de7adafe79a36d71b11b3954dc3cb3652b8470d24d94bdca3cf013675ef5103a4039bb96a886abc650e69f5747b2c925ab35465a506ddf7db2afc834a6eb5bb6eb774dc6ee8966a77782a3b065770a55b6fbf91bde4620e8a1eae691dcef8983ad0d5fa3d813dc7236a466cf751c34702190389d0d48b8a}
\pessHexLine{3b16ce6694c208a7752a0b5c33c0e53a4de8434f09a25f7200048c2dbaaed71cc4474d7c8849e0d73a5f566ef1f41cdf3dc991eee772e7f6717488b7df65a9ce3b6c10b8ddab5e5cdc8add45e804ea408e0a2e9221c14e1355e41581538378e5c41e034fc108e588865c509b9eeaddfb1abce956fc15901b4b7aa796b8e736a5257afc7dcedaf658ef88575b916382b1a047792b3a71066e0b2f2087f5c11e85}
\pessHexLine{e8af01cc274b6d93a4124e944d2945b677764711c5800cefb2ae0ded984294fe559a0578e4a5a1c4e20e16515c60652c86b107197a98a563ccd945a4deab79a1dd71dad822c41bb696fff683cacdc4f25e62f566ab8cbd1b1ddfc4f1c0b3a574b5518170e141c3a0a5c977459ae225c7f8895aca8ec70bfeb165af28e812761de1923453dcc63acd2ff52a855e1d2dcbabdb448c4f494eba9bc2b892a219872e}
\pessHexLine{1830af2eb965df7f3129b210b0465f36eee3d2ba443a941fcac8a0b8209ade2771aa1b1dcf791e5d632dcc9c259bb86c38acbafd8e1dd937668b9f40e795553b0eca8b6564c39553d170e5345d17d12afaa3d521b8a58d9612b3cd2dca0799dbe1aaf97d456a9fb2d4f20b1d7aa3bd2f8d4db74177947f0a05a3ab97f23268958cdd75800e60f4816f6a0ac0c6abafd492225b76eb561f22c8a87cbd82b57523}
\pessHexLine{50761da1138a221328e38cbc63510f471dc2c70c735448f6a42ec5cce50ef6a6bd0cdcca7672f71e9effd22d63af71c29da5825f2e345d73509b73efab098e972e64dc52f065bab9ea7227812c8b1595c8c532145f97471fbbc5f3f92a2d4bea44792ad82a3a3a38c7b9f845e3a50b164b1995b7c7b99ca364a6bcbcd7e75949f76a7a8b6fd4638dfcf7ac2303aad11b077adedb7de70480378992ff1a65a291}
\pessHexLine{4d25eca229b4b910baa6226a3856cded67a627a7b66732d03d2dc3e75ed2ec4255ae329281ae1e63d5499b6868aec76f48ea2e6fee5230ad80c6dd7c5cfb549a89ef14055fbd0db96707b5e4fe8106fbae057810fa11ea620be22b7aed40077bd0410b883b237707f4bacdbe5749913a1c76cf4a2400fa08536ab4112bea376e359ec85a9f845319fba6a8db135b00306e55ad1cd76755f6e2ca0c402b111d80}
\pessHexLine{9776c33acf0e402996c47e1c8f9fd4b32ba1820af0ed2b30b16b1c909750671ac8a51e1d1a198da3cb862ae4a04fafaff13cb8baabaabbf246ad5558cc9614d574c732db0446c395c483b0f8906f45ee4fc4ed22e43a5d9d5cbb2cf099be43b9c44ded56e5cef72a77906f0edf90e85855bbd2b822d4aabcd45d5efbe574d020c9a7493adfac0d79de703fb2ff22e767f64dce5d5e79eeb8fcb98c35ac3868e4}
\pessHexLine{82b08dfe778e8d8950af802d31d2393b51d92f4d125f34fc5dd32c95ab8e4d088fe901d93b5d55ffd4e6f387f8a5dfd7b856b9bc36b8ed5dabbf9818469f38b2f557b6a1cf841b91ba2e4e781c21941180275d2191c16a24d6760185b8e2c3ef8e2973ee64721dd82bf0573417771c4ad2bd8539763c6f9aef291f8e9f9d8e1f0548af17584a8437fa59e33ca2399d33d0dc6a7cdf49a39f7924278cb520c369}
\pessHexLine{2a8b33da2de77eb3045b0e9c7a9aa04ce4d3b980ab704d02afb1df264815d16d73b60c936b4e78bd1bdb60a89fb798d28721f30abcee826a2e2021c29f0f58d768d598da4757a14111b0ef60d4baebd607f1f08065eeed2ed0c68aab3e6d6667e1fb03d8ee7d5fecf560ce49ef855f1ddce3adbc2ceffb1a3879e0e4c7ccc9dd4fa37d6e176b5970e7c5aa98aa2ba82a9312543855554dabb02ae53120538be7}
\pessHexLine{9099420f8377093a8812d721ae7aa4b86a4f6742774eb05b12b923a67d53cf103ffd00e2a78620387614d56a87568654ddda8a26d6eef43804d01e32907a6c426ad5567d7dd3064a789c5a6bb7be1f353a0aaa4184e3e9aef54e6c4fd416bd0f41efb5482df1df26f03b72fb60a10ebcfec4787dd713eca16dd6d3667bb5ef785309ff21eaf4d1479d3a30a3239b60bfec86bd235096e1d16f1c4a84bde1e0bc}
\pessHexLine{0db3121bba63686f5ee75dc27565645d849c74cc4b9eed18f73ad1b17719deeea6935cda2d3f7789c349187942710a8a1f5a34ae76ab42935a45158e958ef9a7381d4066b589c3bde4f390853664a11da43a3db55c342192f5fee4ed867d2834ac1d6acdb0aa186b0a626536db4ef964941c66edf4f913d9e9f37dd2e02ac7ecf90ef9b7f59d04be1600ed340e1427f4f37a4a60bfacb70bdb69184589884a29}
\pessHexLine{c1f4201943669381de94c7bdd5474357ecaeee503a7d3b0c0ddd68dc0de276627be762d23e5318f60b5ae942064563e3f2d5f2c7e7556d4fe57672f8a824cb477d84a9ee6d72e9ea855f87f1869bfa8c38a3dc4f3faf3cfdbcf169a54479335fcdb676d3308efd363f450f17d82446fd864518007fa15e72a1f2b11b5ce2ce4a250d3c1d4ae57ad737ab6ade83f9c01e45be69ad2e7f0791bd8bc0de415c77af}
\pessHexLine{fc7f08bb5f76047049055b269432e250a9d04d1e0c71df7b920add58b256eacf7a9107f7625b0e52e110f52de0c99c58897e28598ebe10dfcadc9567f1b5f8f0ff01504b030414000000080000002100e9449e9cbc0a0000bf5d000049000000757073747265616d2f5175616e74756d416c672f436f6d706f6e656e74732f456e636f6465642f42697447617465732f576f72642f436f6e74726f6c6c65642f}
\pessHexLine{537761702e6c65616eed5ccd6edcc811bef3292ac861c560865ef89083121990b5766040d66e2c051b6021ccb6667ac4a6f8332139d24c3606720a76af7981cd317982dcf3287a925477b39b6cb2c9e1fc58b6138e015962ff5575557f55f571c86763e72c59ac5376ebe7703475e1f997cf7f0dbf5fcee839250b0f4ec31044630629cd687a4f679ef38e8694647406cb784653385d90a94fe1b9f725846c4a}
\pessHexLine{e38c02c96046b369ca6eb0178b21c7f6390b299cbf397b7571f9ca734e97b99fa4d9b15e0bae28899cf133c78992d932a48ec3a24592e6d881c4f9323a0d6fbd3731cbd5658292559ace12bc1cd338cfbc57f13499a19c2f59fe3b92d3cc7b493236dd611cff79b9a0bb0cbd7c208b1d867d9ba433ef8f49ea38cfc6bf707e0967499ca74918e22e52d977fc805d20c3e933c7b9f25906f364bae4c690db068c}
\pessHexLine{5b6a4c577c69bc7ab386ef3b17576b7fef89cdcfe8346749ec383189688696a515d9f16a82a3a2c5322737b896a573396bf52ad7cb71ee49cac4b81fbe22398163b85a2fe87bf841a8c6e25bbcf292c5245d9f931b1abe52577967ecf5c066b98f5d2e48febe9cea68e1afd1ba2404ee4a372c3f27eb6499839ad313c35c384a52320d6986ddbe16bfbd453143b722138def599ac4116e0e762abaa3cbe5345d}
\pessHexLine{a434275cd3f7dc3063b8f2534ac757c97c9e840ca6a591845dd02229d07b9aae01e581640ef943a2ec07dc7e9907b8d7333aaf8ce51e230c81c7505e4429caddd40ab90ee0e728a4f35c9e4cecc6b7577700a9b1ece617739df3eec7f0f8e35f818dd4aab8372985c79ffe21a7f3b8b4cc15576bc3df150bb58e1792d826e013d74637166b9b028ec524e72c436c5287b1dc08383ec1f623deec25f3d731cc97}
\pessHexLine{31305ce735228ef49693177cb27948f2b78830b2fde48598b5dc5acf66046583aab0a68c6296fa16f34ee6a6892be52ee038e1428849747c8b4bc1224d6e531209afa9b8122ef2c0104ab94b6de343df14d30d5e647ad11f307620b49cb174bac45644b32465b91f71737b11070375e641418a972705f64957532ee81526138ea9f1a7182d25ee72a972d30b1732b6d7dcac52f3c26f2e698412b1291001bddc}
\pessHexLine{330ee03497395d0c1e53f31811a41efff677f98be901196e1837ff07b6f6eb24e4a6cb6a46af41854e0920c1a80324060cff988aa14a2177d164eeb07886a9599bf9dfc8d6c10b9a53141b87e36518d2b1c535dc64fca2e2253cceac549c513b8fa9c22c543183f75897b1a8331e09abf40e473b852458bbb052a90de58b4d31e3a1c2b1c6c2b144a412ce446e31f7c9700f30bcf2b41ef5a32b7442ae9f7654}
\pessHexLine{e968218d2262419a09fdd3840d2ed70a3c1df66fa0494f3c8193a27ffbc1df7709dd7b734686c7040b137952e82a47df03481fe0bba6e2235b863c6ad76224a468c034f7387100afb1fd96c6342521fb338552d2a336514fd40976c4595e4a0456b0a0e7e27eb812a702fbfd05621696873b9d87e2224a9de11a5848a3c9fdb23dc34291c077429822571d75e3c1486f7687aab0cc502add93f95588908bf17e}
\pessHexLine{0a8dc411479df9ff6236890a50f91ced90341b1380e9f53d90aa3edcc02db70893a7f56828414b40d2a2e02d328c8b6b486e2489814620335e273ef809e64be250b2cc99e1aeb0789ac33c4da2a2869bcb182c8e0589670506612e794b739e70b5425dc52d27d877a2d69e24f309976f1253237d6881bf21daca687ba46dd7152684105feb9e85fb14d230fce5477d763166dbc5530b19ca0991fb4fdcd0b075}
\pessHexLine{e615eac3730785feba0ffa4c89a93be176dfe0a0045fb93a4e54a540605380bd23027284abc37b4587eb4e785cc6e220b78e5691cd27f12dd5ba5bb751221055d05707174b5ab67b7ad698626ff06b022042745d870308bab7983521576ee9574ddf52e623e17430de27693ca34b9b219dc32a72d03c81039b42b0f253a45deda8544ba02c6954c5f502f0039e3e99012880a39b75017f7e70edba1b069b51a6}
\pessHexLine{c7e84fd4b557659f09a6d02dd1447de88a60ced5a94a6706a53e9bab642d89e9ae5b73b84dd5b5d198361a4f5a6a16351a8d923b5a84bce4b6d23ad51cb62b85755806b61476fbdc75485afb27adbbe4a5dd4bf54940f50c1f36d33c548ab939b5b4130035ae88678a022d9c4e3263035a34f5d98ae2e84170d460a6601726cd0051de47aa76a98186eab3da5cee66349e6582984b70121693e2febd468b3c11}
\pessHexLine{ad190de9344701c51e70ef11db1aae114ea8bc61af76094125a3123faa2325f3c75b053cc5fd0b61bee400225b54be7e9ccc960b6c5364f205ff5b8dacba5f5520b91b954235186146512b54032116338be1c0edb16942935e6b5494ee35b3de4d6bb96d5dc12e7aabbd444361b02d36c8aa8763cda2ba70d750fca356f96c5ea32ef080c72563a8ef131550cd5b6b6aca061a620652574b9776bcb5d4b1d1eb}
\pessHexLine{e9c885a0492ef8e49e22dee2e58be28c890ab3f8e304e4d1f372c24263447091e46f6984fdb9c7fc24272efbc7a2b527810124875fd9598c5657198ae186a04167311cd4c50c1a6206ddc570d06432f4f909e0587a8e7982b63a45c6a8ee13d53855f6935534dfac275392e171f203261cf60458d1f49f7f43b6bc41b183f2668ff06f5572687cece18fdd3e59f1cbc0e697bbf866e05aa73980e1ade65f5bfd}
\pessHexLine{f82007ea20476a23f3d6cf849f2ca7d0200e76a170762d1aea24c38ec583fa08b0e822c0f851b903ffce7656cafceeae4a11dd5d5bb7b1c67b6960e262e202ccda2a61e1ceda26f91a1d03fd3bb74b7aa8a48a75713f0f0654f7e035aa86c66be3f266f68a4f5a8e51ac9edcc3eb128f25fef284437e9ba4241e2b798a63df6c34a62e31adfbcd7bb8cefe9632473513f6bea395c09584bc87c87b87893dc343}
\pessHexLine{232b301d84dbeeba164f75a56bc3a2c3c070b00186770d840d6d1b21c5cc6f0cafdd7c2c94221b15da4b95ba1235f384d53af643c5c98f67206bd1b59595b6a7de03b7ae5b1b686f56baa6a2c5b27268c9aef35cd735588ac0a4de4dfba7061760abe73f770fb054ed1fc1055abeb178181f78d772f3ac1e7daad1a6e1322b13cb0b214612224685a7d4d13d605f70764e504501cf522fa897ada388b7e8ae65}
\pessHexLine{19c622c11cc8d2512482bffdcd0b9d11b02f46b2cbf54e74afcc4b5bd85ee9e74f4bf7966cd5c0f70e7cefff23dfdb1a483e0fc2b7993c4876aa95c232095f6be41918df36c6b733eb1828dfcf98f2ed627361d399b253beaddd0fc9f96ece8307d2f753277d0f5fcb0cacefceac6f6b15b42fb1b68936eea0d93e15e2f87f9800ae958e03033c30c003033c30c003033c30c003033c30c0ed0cf0e627047a7e}
\pessHexLine{edd7d16caefeda6f0bffbbf9c980e15bbc1656774b6e767f2a564d7600ce554f754872b59b4b3dfc77663fc0f30a7b7f0d76fb471c24a6a8bb00b5e70d82faf306b8a18abdd42fccf2c4e0091f843fdec4017f551b4e2a12ef09fe1323858fcac5aa80b4794163291c2a16f2a2450a8f3fff13cf4d3a0f1f7ffe97a36b753e7db52cdffc80c09e2fd0b13faa61d3a4d866e618cfe34daa8ff315d9831fb8f54e}
\pessHexLine{66c5646fb70426b76531232c95cbadf6080396db816514286f07ee1c0686bb7b431c78ca38d0f75edad30582feb7c78640b0652090603144027b24b07c2944bd4c12019fbfe028039667ea0d36b5b7c8b542fb440f1e5eccd5f50e49ef9dda27a5b0634522f546cefa9b22f77ee3960b9577d63a3ba160cf75cc971f2aff78daf75f1aca8a53f0159a669a17be2edecfcbfd3f99b7bd4a55e749adaeff2dcb63}
\pessHexLine{9a0d8e3f387ed5f1dbe0b1af5efdc29483b97bf1a26cfe5bf545daf8b7bc587d1537bff85f504b030414000000080000002100d64b0c79260d0000d65e000048000000757073747265616d2f5175616e74756d416c672f436f6d706f6e656e74732f456e636f6465642f42697447617465732f576f72642f436f6e74726f6c6c65642f586f722e6c65616eed5cdd6e1bc715bedfa798a2404c16d23af5452f08}
\pessHexLine{28a8ecd8850047696215296030f4881c7287da1f667756129b04e855e0dc157d81f4b27d82def751f4243d67fe7676b9bb5c52a41cdb141047da993973e6fc7c73ced9997d7cec3d4b16cb94cf02417ae33e79f2e9933f90aff2097bc9e8c227a761486463465296b1f49a4d7cef6b16329ab109c9e3094bc9e9828e03469ef89f92908f599c3142333261d938e597d08bc74440fb94878cbc3c7bf6fcfcd573}
\pessHexLine{df3bcd4590a4d9c0ce452e188dbce3c79e1725933c649ec7a345920a428185af721a8b3c3a0d67feb3041ec72c1699ff3c1e271360e829177fa28265fe539af1f116e3f0df570bb6cdd06f9274e2ff3549bb0f7dc6d371ce85e73d3efe8df75bf22c89459a8421088aa91ec7374093dc024def22e0199926e31ca5ade44238aae298dde274f0f47249deb44e68587de34be9666c2c78127b5e4c239681ea98c3}
\pessHexLine{2f3c4d6054b4c805bd84b96a3a1754dda72806cfbba62997e3beff9c0a4a06e462b9603f92efe5c2783c83274f794cd3e54b7ac9c2e7e62976865e377c2202e8724ec58f05a9de225882566948d0562eb9784997492e88a1e9cb617dd24b523a0e5906ddbe94bf7d016c867d14f331b948a6d324e4648682006ba402e54b18182ec9923c851548a1037930579148831d2729d83c48533229683a63c2b3dd6e02}
\pessHexLine{a6ec3a0b680a7a182b3d2a1219484ef804e43d6153d3042a06433903f2521fe06e7ac8c011aa5d57df23f0d3d3dca9d9a1270adaf6216aedaa67a0c9bd522306e4eeeddf093f32b3839c5246ee7efe97a1e94b4efbf27985c48599ad9184e2a78e84225ea550336723213290a45ef20c20c9b86621173238f154ab9f4c5fc4649ac7849393cfe420d3dd175ae346c665062af3caa1ab22c47e1591c847a52572}
\pessHexLine{6d62a7007e82a560a785ba89f164f98cf23823e09bd61a17009ec69ea4b1fcf17506303224218b22da6036a390c533f09383f5b45a4fafc1e98cd4ca9229af5e9b43653d25defabe56c309d1b07502480c035181e475fde4430d46001aec968e85358471027a0160148c2453425b2d09b0858b4ce1909c5a5a4eabc5685ff8220f055fc016cdc57294e551494e0d66f4519bd00e6c689d154574a17b5691cbd5}
\pessHexLine{56df0775ad985a40af1909005032cdf04eacbe13cfaddc92134beac1f8e9e12e30825d80fcbe6f0544085d2cc2a5da2ba0d708c8cc5200d0a990ad1c89ca988004f8af7c98de34ba2f81b0c1e938861838d3c45934c2cdc807e7973d4055a0a9bb5ffe3d02c33a22e934bcfbe53f6ad83484ff433c33967f02cf3b32b44dc5a48c6a60942565739aced482b0499a56c1e443f0a841552a5042a99dde9a7efbae}
\pessHexLine{58cb4d05cf353eb571a2801ad209762cb5b94893594a2308c553179441b7371cd21dc4e5699a447277d751bc426c0c263d1a271028a6cdf1e09f35f9c39ede0ac87f8939342e750205b9e92c49c1cd22b4003fc2709f9824c0240d804f3abb51966e714b6b54069936c3d0a3370f2036b7301d35be621170c7c784ca440bb7ff3dd8d72bc11607e36a372e99b1defdf44ff54bd95832901f5aca031ac68b2444}
\pessHexLine{256715fba800908d0a936bc825680c71a5da84218404c34ea61e87ec75ccb266db38531d766b22a4a7e7857695c7bde0b16e2b09fcf83347deb839dd9a4cce300ed1c52434e10df658ca6c8fe8c043f2dd29c923cb3eb92d227018334e1960fb1b9b4abe71a4738c5295d82f2549672983d5c85d1d937ee08eddb28987dc5925656da138323a62df8df83ee4fd61ba643d8eb5f9d9469e469cd0a7d927daa7eb}
\pessHexLine{55eb1003622d1dad9417d128b4b35b0126d81063e26c470de1cd91b78ecfa355b4426b93de3384d121ac17cdf9cbe9199a6e894f70c295320bb2fdee2b2bb0e680c633660b420a0e0c1048ff0429e3ffe5b2a58fbb4a7196dcb7fa5e252411a5e7ca074cd112dc40db5ab95990dc905a2e2c13eb69c988dd1daa931afcc1d89892d74eeb90e419e8cd09b58b194658d27da4165b67a2ae94d058662cc6fa03ff}
\pessHexLine{1b7316d138fac460b527513b573b95d9002c2d34aa5b89a0d0ef0712f3d09896498a7e409bca608e9401e4f2a0685755151e0c4dad6d4ac36ca5f41ad12b59dd45708f162182bb0ded1c64b7e5752cc15035804f1820b858ae45f0643ad20d23c9c3a188d24a2813e8a203b9c93b3e0f4f0c373881ea75a2b4ba3dfa6f82fd664acda0c6e84660aeecdce824792c37ff3650dea72b29c62bee5476245447bd2b}
\pessHexLine{2571b824af0b1c449bce86468cb2ae24d16fe0c0c9ba800bfe2ba3bf7c502f67f5a325e810b64da808a3bf61f1746a2241d99e694de08f2aa8c242d54466acc18b4acc2ca33b39f942bfd6cc207a5e92e452bde304b1d109be65ba09920ca59ce27b376f0202e331cc2393310631f752528101dab54d25bf01421cdb1841f791990f61455118c53b8794b650bc6757dc168206b183441c7e796b6d1262871aef}
\pessHexLine{97a86048bb78706bb1409996ed530aaa360fc82c3fce36efd2869dc7d85e37bfddd346e684338dcb9722c091a5dcc7b6dc3307aa92db9cc66dbfef9478ab72761c14f76bf5d7fffeab1dd4994d398063f70dd3bb114d99116bbbd24039e9e9a261bf88d9606255e59d93606e29295e70d0dc0e023c990ffb6bf14224b3191698a8e3f18a1e20aa7c27cc45a6d243440c092fb1b067201458a8664c2c7da25f07}
\pessHexLine{89949260b9c0420e5695158ac917d57a1e74a2cca3a9ca3d172cc68805eb4502cf085851a8de47356fa68f00e126f27944c538c05851bb102e41046992cf02c43cc3e82640e6ecc30f855c419c4c72d8a26ca5e01cff3623ddcdd5a0989ad10435da1a10d5e64760080859bc8a67f34e518ea6fccc2e5c136da2e446626512a5b0af854273f45745d80ad77bc0d9deea14808fdf7e5bccc3a7955d43a0a3b811}
\pessHexLine{e02df9e493eaa2d4738681be0a0c8b5c7a4b746e78397b560eec347acf57d15b4546f8f85cdb9e8469fdc7095126e90bcac3d288f97922be6011f407337bfbb3225cf48f65ab570a8a5a5503a8f0bbfa0da545db9db69579976d65deafd8e516dbca2a8deab6b2d6accaa6352703a50e695c15763a995a698c6b76bae1723952affc823997aa8468bdd866b2fc12e62ef618a579135e9622e9b56a6a5755455d}
\pessHexLine{35ad64172adc5174d075b9dbcc54c9276c59a4d5c357ea24e43e71fa0a910a5e4a8bacad899554794582ab3a5d96f7acab3a15950450fca8b027b8e2b5adca5aaf6adb747464402bb8eaef24682ce776c6318e564242356e582a756170a6d871224ae56108b6680780d305327bf7c6a232b738c9b0e2daa21c47ecced2ebd8e9e05232c5a9cfd7bb85daf37ee352e62bfaac4453185e73b754aa64644341af01}
\pessHexLine{8df7249d32deef532c764425069caf0a430343c5605636a27d194c5d70b55783a9e04139c22dc947fb98ca5c029baf6889551d6fce1f61d42fe3e039bafe39f3b36514618bed5a6cd63c9291978a1210216c1fdcb535b8f04747aae7704debbbc80f21bf93c7a131dfc3c25dcabecb311b9443d434c7980178195bd094cab8d8c925f19db10993818f9c8640a37e629cf208d8e4e3c08359f38c4df3501298f2}
\pessHexLine{5030cc26a93c72c1f09d74cc042cfe2ad3553293a8ca7309996295c7733c427ecdbc449f9666213cb06b34c7a4374a33d1322316bddfd9a6930de1a903937fe2eff74f40d7cdb67d62ba2de543c27a48580f09eb21613d24ac1f55c2ea96d7af86fd43feda94bf3a1cb664b256f2201704be766963afbed7a43a52091aaaa3d78fd431c19a8187ec7be7d977b9673513b7afc10e39792527af7b4378c8ceebb2}
\pessHexLine{f37a49bd6f79fa857b14acd311908613209e3e0142ea4e80743bfaf1b0673e3eb063649b9f52798043291d8e076f76266dfdd9954dcea7c930c8bb77b4581f257638f76c88ba67f7b9ba7c268f6b544ee3aff35253589377f69dda1ae014e44f5ef9b2be43a538e3d0c93bf77390e10373c7c3e98aad8a55fb048cf535ad4e2505a764b509d6a80ddf94483b1c6d3715a8e260bf1c2c2fd1c23f67a66c6c6eac}
\pessHexLine{8e881c298d4d4de6460b9509e7d509e7fdd254ce6ddd14efe872e782ae4ec891bc9b7877ac4cb76ab703975a84263c2afb54c50fca36ed60698a6149c626b558baf64a93445b4fde27132e31f79dc4ba0f0ee84123f7260a2f1daf3ca06bcbbda7fa7b87dbde3ddcf4fea1afb5f730d7a3ec6c5daf49a9fb50ed77a1eaa5f8b1de87aad3867be36745e17bbc1f65e6fa30ee49e112ee7efa47f18109bdbaca1d}
\pessHexLine{aa0dbce0e1ef526db063b4df95f04a7725ee912997f79043cafcfea6cccd1bd9f65bd9969bd996b975a778e657906d3bb8ea2eb131f7d60d9b478dfb4dc3575dff908f1ff2f11de5e3bf4e347aa0c4bd3390955279cbe3dad4d52cad48ed4d18a65ec73a39beee89d97729c6eb5801d8b604b0926910f385a9779af35bb67692fb377c3cc87cbf0a42358c48e52704cd99bfca2766dae07964c71fbe5cd24208}
\pessHexLine{48b1f89aa7491ce111cb81f9ae940f32642944d1429ed1acffac95ffb591b19154e3b7fdcc67c3aadfafdadd2752fac45988778fbae64673963fbe646c4e1dca2c09f6c465afff2ebfe3f539287f2cb47fa913b8e073c9b4ed8b71f243c3fadb5d32d46a73bd6fb888597670bc83e3eddbf1da507f13ef6b616ca32f31b278a23f2f8ebfb99f1f87bfd543f703e6f8f0ff504b03041400000008000000210001}
\pessHexLine{d8d5627b16000082b6000045000000757073747265616d2f5175616e74756d416c672f436f6d706f6e656e74732f456e636f6465642f42697447617465732f576f72642f4379636c696353686966742e6c65616eed5ddd8edb4696bee753d4622e224d24c5e301e6c28033db76ec4100c7496c2f268021a8d95249a29b226592ea9fc90498ab41f6765f60f66e669f60eff751fc247b4efdb18a2c168b94d4dd}
\pessHexLine{6e3b33e84464b17ecef9ce4f9daa3af5d538789a6eafb368b52ec8603e240f1f3cfc03f971b7a02f68b89d90933826ec654e329ad3ec822e26c12b1ad330a70bb24b16342327db70bea6e4e1e40189a3394d724ac29c2c683ecfa233281525a480f7cb28a6e4c5b74f9fbd7cfd6c129cec8a759ae58f545be40d0d37c1f8ab20d8a48b5d4c8320da6cd3ac80026152ec3627f16af26d1215f271083dd35e3d4d}
\pessHexLine{e1714293229f3c4be6e902faf934cae63b9f0f7edc9d45c50f59b4898ae882caf2df85c53a8ece262fd255349f3c7bbf8b2e26cfa364f22a2dc2a256ea4d382fa0d8cb34dbbcdc6dfc3bf9242afe04d5e59327611ecd7b7c877f5f6f699f4f5f5f86db1e9ffd39cd16939fd22c08be1aff5bf01b220a8c2fe139995fcf0104245f47cb220f8237eb2827cb74be43b870c69208b134a657d82e3c3dbb26a7ce96}
\pessHexLine{65c3a713068f9c02a5d3240892704373c01ed53a0e4f53f86ab3dd15e119b465295cd6aa3fc54105c1459845ecbb9fbf098b903c226faeb7f417f233c56fa264054f9e4449985dbf08cf68fc4c3ec5c250ea325a146b28f2322c7e29ab1a6cd7d7c0da3026087640da8bf03add1544d639619f0dc920cdc2794c7328f63dfbafefa09bf150eb134d2ea22c4d36401c28248a83501434db6614500923fd05b932}
\pessHexLine{268c6040f88ce4c0e42d7612884ac2c53b182c7cbe0da38ca44bc278067dca270468bba04b5504c1c16a0908fc3360051f3132a99e13de735e602d4a7cf8f56f2422ef46f0e7c37ffe377947c65ff3af27d00c898630dc8cb257e5d377fca9a829825a40d0e03da3e798fc6e38248fd8bb17510e6a4a425e75045e3f86f725672779bdf7aca5811cde0bba2cbe05f575c507011d1b36157d85facf5a968fd951}
\pessHexLine{a7b3125607b17c3e4be8ccd93863f1d397dfbf212b1823685da00af21ad5ac2e80243d2bc228e142965f52ca80a0408044ca8365966e489c5e829ec6568a94aca14dfeab8e0aac163b7ad3d0f002c0005f4fd2e5f3842c7709b100893cfe1a1b5ac661f11d283f83fe0af15c2a58afddb48e920b9ae526cd474d842648e8a0a42d390be7e7486e457b3bb51902ee26b9eda8d0c937c928231127e349a2863646}
\pessHexLine{9a705291799a204c73a069462927367818174283610dd72531b1de609be611aa3b46b2986e3661034467314d56c5fae649e7431cde37f298fc9efcd640e9a3c720b1504d0ed699bcb5d734aaabea9155058e142b45833301ff1179be4b987d9ca0c99c01f44668bc269b5d3c83279b2967db2bc643a41582dec6c1ad700e7302a684d02b708690834b60ed2e299a985422fb8e70a9ec507736856060e3eb0ab3}
\pessHexLine{ca0a47060384544cc90ec9ca7ae284afd69d20d866d10553458ca28297b31a1866c0c522da82628a8aeb59bedbdc82fe6055240b9815a05bc3b549d5b48fa41d1c0c4451a99e5b54f370b2112a9cff23d5d4e4ea3b6de4c3090c1d78f76008bdf9a72a7eb8d6e6495ad81a44b0c82638178fd583225d2ed3386a18b504699414592a7bc47e2f764cf815872e2326827f254914a3a14458b3dfa0a07361b440d0}
\pessHexLine{81f7200c5f8b9e3015c5a1cf102ef188df08d06f109edb2d4d16e201f44d3e50e3f1556665959516a0d3656daa19ad10fec4420d40992123cb1a1af9cbcb39a95fa94a977ceccf54bc49377415fa59c624256a1af193308eedb6cf1c1f8cff1614ac8f1d2c71dd22c30accdcc40c3a283f5d85b28e79fa8ac3c9ef388b9e31378459352817da190673db903930edcca9e1eaa3e28f4beb7532919a3fa3cb0932}
\pessHexLine{46378ffbb0ba0bb31f4a767b48e41b2ef9dee268d3141f15d35d86e65644f3e1e4a1cd45b539a57fa160fd7e02fe412b51021df1f04aef9efe6cf05075c7c057856a86dbedb3a271150eab6649e51397f35aa3dfd4975b1c446c26d889637752a976615a1fbd7a642eda683aed247652517662e55dd5965db8e9a5306f80850db4145c7c12e674cca25bdb2c5d65e14605b84c0ba887b99a23833ff03a6e9e4f}
\pessHexLine{ff914445985d8b651f7212afd20c66341b24c16483c174193357be343048ac1df08896629c20049bb12ac75b7eed613d39619fa731cc5f484e37d006502ee4f3ad7da8fbbaa0db9b272d5b0d81cff8aa8841a91c3ac427f6be5469869b8ca776250c93944f0d77763de405bcbde8fcb120d0459fd7e92e9bd3310f696c69b6d9f1d5331e14e1eb25f48ace7785258e0fae285b0580ea683609be5d92d32d2a73}
\pessHexLine{ddd3652b363f40c572d58687584e47487f98592c0b9a916c9724dc76a639e5958f02e44f46c3052e1186050164ad6821822fa7d129ce30b108406c059634d6cbe66c54bc6c007d8a4eadab7a65df06da8aa519f2afadbf01e9f91238ff10df2b4eff95bc9da247ce0b64741993197b0c9efb231e3152e1a2818b4a58743829b230c9cb3019af9521b4ef4a9be0fa090b3955d74239f83981310c0ebc4012879c}
\pessHexLine{dde48c82d450eedf30fa063a5e32cadc9d442c646329780008c25610253647471f390684e6d096c10ab10eda12381d3a974a5d74568147d13890ef717040725759e821197a9cb2252e29eaa557523af448e45b6b5bd3328cf9ae1ec2b4d7a4c534399966f4bd19c6c4fad4136bbb650c909395d1053f89af651030bb246ff3757ae96618ebf3975f92b7d1742875c2632d16dc26555a517468fd986c7c44dc2c}
\pessHexLine{179d1a721e96640c1b4958a78816eee1ffc047abec245b9101c60140c936e820543e5bd583682dfcda67578590777309519778dc7d82bb7ae6615ebcdecde7a7dafc85f9687cff08a0314993710ca53495cc64a84dc059a85ad4ce07aa7e72392fc228963ad82af45800a55d34cc451e1f82ff3f9fbb055e15637f4ac9875e117ddc25b307fa6345540936e3e5a0a54d25c1b29666195fd18466611cfd851944}
\pessHexLine{3e50bbdc67cb585b94685f9028970aec22ea164d0413ff75c6f8065d5dc7202982e82ee92bc9c0fa6891daf2cb52f834e28992fff7bfac27acd9a9215ca5b653df97a32ca5745a56540e826ff93bec2834c5501f463910d6f454aba1c758546da52a13c2952e71ff0cfb2b58556fb0ed43bd2cb4c397ced6e698f11bde80e5398a099815e3cd3abc801e5da01028c586e52ec08b33eb168ab34610a121a112ef}
\pessHexLine{feb1a11fbb831a7bca1eeea182c5e60fd4bf09bd24a87503c3115e465774d147f3b2aa3a69dd232857614594fed675abf9aeb353745bcad157a02c60f5435d838a98e2bc471307bea47ad0b67470db1a63387f831b9c77718c9bb9c6453a66dbbcac0b846c829993d36594f09dc4a7b85b3a2af2206f9a94c2ff43743fe8665b5cb3c96c2bf471f1049d2dd5ca8c235447bd17b24be4da176558850a5e86ff40}
\pessHexLine{0620d98c46c3720da784b698c348f0ab9e3ad1cf9a53d067c1e566371eaa14d6ce782c6524e7fe0d54a84b88f4c7b511a991571de22a2178af0d6a74a28995301dc9dfd89ce9d74543c3f62b05d4d01be1bf7bb7a3d458a766f4c903f2418d99a1f78ba9ae6d5cb3e9691322b8fc03bbbbf83d6ed2eb93e77624ebe6935bca48ea9d8cc287541981a70cb87f6484fce3bc9c7794ca8d0fe63d8f863907e39a83}
\pessHexLine{b04e76801a9bfc9b2caea8d79a7b6c7373b926fa12b86eaa992ed0aa12be3a3ba902d1e0014347bb0f3aad0caeee365bdddfe30d8fbd2fabef342a9b1bcd87c52c94392a2d4850ef7e77867a8e79d8dc5607f2fa3636b429b40a85ab6ce8843135711b09e8488f4a73932ab393d295d2bcae116751956dd19a79b4ba3f1354ec932d6aa2fb9e5f3b06b7ad530cdbac74e2fd17d8fefa3defafea54b594e975b1}
\pessHexLine{bebdd72d20129b431a94cc7b74c98658b7359ac46c02066bbfb0ee612ebd1eec889a93bcbfa87a86e7aa766d76cf084acec963d321d7279ef9ee0c9e9e07d5b9534519936e1393ba2af650c6b53e58d46f1f05dc5747751490aac2f250c42e55dc4b19ef37d43685dc36429b5276a865b762eea99a7b2be7beeab9af82ae86270f6232fdd4b4197ef3d5d37baabfa0167369d77f757dd7ec2e1ec461f47119cf}
\pessHexLine{3f63bb2bb6cf5bfcdb730b901d26a09f11e8af1b3b1b82baa2f432066e73d0d320ec3bec7695d33e5abb61b028abfa6bdfd87663f4b88c6f877951eb37eecdd4993b8b927778d01ad830ab54d458bf7fb059d0c58cbdd5c37ddd753238aae70daeb3aff35c7398cf2b2eb2c3493e3f9491f8a256d179b8c07d3783c139fba2be62c823808fc939a3372b63715b249fa1cc0c6a9ca51c43318f90b3c771c15d57}
\pessHexLine{0694611f7335e2ddd5add6d143aadde3a7d6bd32ce257bcf4dec9600a8684930844f4bf833dfc867c93a1a479b07e54b3dea692c0ac87054a77032f304f8d61a825fc7d4dc2b45a062a0322673e067d3d32ca3f936e52b423a73824abc1b83dc63dc0626b637352db3e366b4190c6d16c9bede8d7405e65abdccf07005bf71039bda59acaa140be4939285e80b99e7dfd4c63bf1da3fa941e3078da90dc4179c}
\pessHexLine{4a33f85f8f2c05653d57dafe22d989a0eb6e14ef5e0b5a3262922b2547d5f57bb5944d1adb0cb4c9be265fcccad479c37058ce12c4e949dba27bbde9fa900223d4602e6038da371c02d10556cf3c8cb5c51c27f03cc0d70b80fd4078482056c0d8480a0d36557bd844f8f48ca7474203c91caf84de22bdaa833a223df5ba5ed2497ebdd97011f32bc9005b6792fa3db373ebc636b435e3817beb1df69fc87385}
\pessHexLine{cc56d145c59929d38b6856138fd01cc24eb2c1a14722f17af366b27d37eb216ca6655778c753f62d76cb6b376b1378fcf6bd5d1d6873877914bf4619b113531a8bae06c24269ec510f323755e7aa001d82ab61932a6fdd656e30e8205d693418c021c1d71e15d76c5727bdd85b33924ed68674a0b75b9d86e6babe3d0f04aab0fa5ee1ea7cac3e333028db7f08edb6c95dd7409d8ab0d8183392b38ccba970f3}
\pessHexLine{2cd8c8f8e59a71397718795912fd14da2d4fbbfa1b0bcb49351c8f0e0ff784c5c1dda035265e0f0034d88aaa3ce87d1d351cf4b42614b299fffe29129491ea0c4d04564e68385fd7f6d2b3d4687cbbe755c1f2cfd14c1e6702d27b41d1d854ff73b9d1ed97065896e1b0a3429347bb1dc8b4eeb7af7835bd002beae263ac808b8709a5c2f1906fbd31fb0901548bcd1bb36a1124be99b2c479195ad20f834089}
\pessHexLine{ae30bbccf0901e82494718d283a1ac44150ba279414b05c16f15562d10d29625f6d072e44123547ac1445bf13918408c4d1d253e6c9818734cc883c6a082c0d516a90996e62159a7c19bc92f6ffb78f1e4951c826c3768d211e24074fd1cb1e686132da76ce0a96c8695f3b79234bd0fcb1b9d50ec741d526e676bd0ca56e6d87e6c7cd54fbaefc7587596fb409cb51fb7aeb3f61b20c1bc102ce3de27b0315d}
\pessHexLine{fa66456810d03f474542f33bc8c69e822917727a8b67b30a73b5ebc923cf04024d52776799757b32e7504dedfc7ae3c5124cd79f8a6355ba2fc556519dfc6276feb65391d89da056faf673a2ddd330d5cec8ee138d1aba569ba359b258c87c3eb32e89557accc6343048e83881a0fcbd5bcf08e201040b771b7060838c1d08e694a99d6f5203ac18b3a0960ee9b2b9b37c2ce8e94e33c204e1c29390b7aa904a}
\pessHexLine{78497c7198c052a96aee4964a90d5bb6b5f0c3c696867c91ad21c214c32f4752856a70608f4d2e7b471cb6c640820e925c9d747ae8b2eacc73abe486f5a2b7f088c8441990c00004bf7f41852bda835ea698b02aee7068e2c15e82618f6cb4c6261a3489deda83dee108b1c5969f12198c2dbbeb2a0747b4b50eb9e5932f1db3305a4a67095de1d6baa92dd6818053db181b021f1d61a8c561b1bfe088a75950}
\pessHexLine{0993c94c461751bacbd1a5f08ac79a74cf3fc2606c2d64ba1770ad51dd83c057ebe79e400626b3ada27a8d63d288eaca909cd8c6fda1f9ee4c6e1b85bfa8adda618e5daac0bcf37d46e26eb250ee4ba47c0d31c0fccd591a2b14637234f12ca68b13fbe547f2a347da52a476198a877352d6c0103d926ddaf01b19f8bd5bf72a95a42a17acc5b3e3deb42409d85e6dbde81dbdc0e9fb846ad0abec9caddc89a3}
\pessHexLine{42005aaef17f7f8b623415f78038406cdcae7227b1fce1efff7538300f1ca4907d15ba54fe92db2df4ab5ecc3b781c754ebbb033c124e42b9901d99f850da9c83f016eeec3ceee174b1c9cdbeaeab08e0c6fce64fe99e75d79de9454fd586c671bbfe26ba1bb65f6731608ea88026712f4cf40e80a04473ef6ee0aff4fc67d80d2d31ccb7eb45ec4183401895f15d87a27a3a58796db193f76dff588173ff6c4}
\pessHexLine{d6d0c67e238ede0c04ed76c8b2f5c0c67daf8b221b2050bd32f2d3c0409b3c38795ab9a8d2aae4d9667e1107cfc922cadfa55122e2256142e409101644b95cd324c079a86c264c162207a29ca39210066cd6c2d24ef37aaae714db4637831abf1195dd2bf3a0c86a1f87d9d5efcbc2b5beca8a6afdd43e12e3b4f7d0ac40bbe2102dbb4cf5cc8e717cf8f557b20f1c914cf5db44340e976063ed9977fcb1476b}
\pessHexLine{fc0b8f76096e8869ef0d0685c427b524917423af0c9deae53271aa6dc50fad82a6fdf08f7f01f5666bf8c39e7ef8c7ff049683539628820edf23471414edee6568811d02af4a4305e7b3a1e589869adaa602aba7c214e13ae42b8179b8a1b8ad37c2dbc8973403f9a4c159ba4b1621a67d955bb3b2cb305b94479ddaf59b7621d06705f75128386d23d85dd0705a7734d5c55552179b6a1f0c1737f648f5b7c6}
\pessHexLine{2a9307a207e5322eaa57e17d4c40f1b22e0eabd7fcda7dd599ba2d71565eec7a8f6686ad67061f19050df77e0f07bf8c038a9aea77f9fa67666e3db6a7329d5aaece15fcad5e96db1eec1d91323973d59e375f45eb8539e3fec67b8a3c7d8c50636dcec1aae4b9c3d915e7c6c52d6bf9880f40dd6f7d905806211b4bf482b5d8556a0e2f365edddc47962a57521fef3aea264161c997f830a29a8cbd050c4c60}
\pessHexLine{dc982c6784809860d69c79ba9137edd9e7952240a04d2fd1abc2f54d16401ccb00220b32820f15b0b57bf53963c536cda3ae33c67bb52ce458fce91005b0e87ddbad9b9e932ab130ef6bbbe5ca7837ac342c2d7962e0beae2bb902c81df0d06f01495e74ddd676fdca6bae805073e0560934b5c625d8dd2cb26b68ce5191071ea6a00e1d878bacdce461d71bb9fb0b83b9f2e6290ff778d9ed7822e1b7bef611}
\pessHexLine{4a4575607e8261c3d01165e3199bcbd6ef58c6fd50a19fdc749190fbbd24793c2171ae3d365feedd5f6a6e48462ce322bff7119306201d5152ccebca6db9246db7d06b7baf90b69d62969f928bed17f8f3f6b13dc05fbb215da05f44d37401f09c0c3981df0b432c53e74f9a5aee849f4fd53df7c5d251fcf31aac3062203035522bd12c6cd00769ddfce67da1c7bce09ee8fb849de13d0078106ff8c818ecec}
\pessHexLine{a2ee0143dae09f7682e2a7ed75ee81c6e3b89d4786a78f6b288169b1d14fc29c8ed91aa1cc1022b76855b666b5e42f68d965277202dcab3d566686047212afd22c2ad61be4cb6403e32ab31048bf1820f6e32e4c0ae08f993e4410df9a3de400c15aceebe766161f7161f771185e1e74bf27dcc64370f819fbb7c93ce318fb2118d52c940dfb266dbc0abc78a567ecf82c9d87964e4f63e4259ec761fd6739dd}
\pessHexLine{87656ffcd466cf1c5c0e4d5249c6752f65b639e750bba3514f04e462a62d1b518b6d73d7d72137d8018c863b29dc7ef80c1ca9ff5c12f419a02dc6f668082d0fdedf08443df5658fec768ee5980e2b314602b5cf30bc837ad2c7cc75ea67c7cc7ccd380b3c7156cfd4f719687752df7959ac1e58eb686f6b79e5023d139d86c76a9ab93612cc3e8919b93d91d23ef028b38aeda1ce9c4911db7a376a0ba68c5a}
\pessHexLine{07d92b65a2d7c83dcc7b4356c52a96adb9140d8109bc12a5b6106bf6694c793b09820f845bd1e0254dc74a0ad90fa195ed10d6bc91372c9d98aa89260b062cfe5f25fed86ffe5004a34ee2157ff8ff504b030414000000080000002100190d5b7ed5050000d40f00004b000000757073747265616d2f5175616e74756d416c672f436f6d706f6e656e74732f456e636f6465642f42697447617465732f576f72}
\pessHexLine{642f44697274792f436f6e6a756e6374696f6e2e6c65616ebd57db6edb46107de7574c5120911089b9a12d2ad40564c70d0c184113bb08d0c02156e448da64b9cbec2e6d2941803e05792cfa337defa7f84b3ab34b52175b71d2a2f5836c9333676e672eba3b4c0e4cb5b47236f7d0cbfbf0e0de836fe1695de0318a2a85b152105e3ab0e8d09e639126cf50a1705840ad0bb430ae443e477890de032573d40e}
\pessHexLine{413828d0e5564e484a6af0f47e2a15c2f1d1c1e19393c33419d77e6eac1b75b6e01445990cef2649698a5a6192c8b232d68320179ed642fbba1cab597a60e8b146ed5d7aa873539043fbd23f161e5dfadcd822fd15ad3945e777e8ffe2a54af78d51e92369fdf2c0e857b5cebd343a49ee0ebf4abe86c385c83de4ab17c37c2e2888ba2ad80a180dc24ea4b7c22e6162ac351714253d7049724a8156f3a593b9}
\pessHexLine{507041ee0c49c383124b53b32b1645b1048795b0010bcf91409ca96d8e0356783d00a10b20e9aaf6c985b498c211655f498f96304fcd746a9484e89250cec09cb22d346070db625e5b8b3ac70d3f1349b92aa59e051b293c63c38eff27cd686c5848f7ca48cda197f4bfe0d0b9eaded0472821659d1c4a30e61d1cc950adad211e80e08c159295c8cd080953252b0a4b52ad397cc889385a498dce4165b1940e}
\pessHexLine{d39034e68c25030a4b32c2892534e76d1d0a00530acdc1d4d8e0065574f896aacc100565da63f2a2787efffb01bcc9b56122785c8cee3f7cf8cd903ebe3b231a5fa9d7901e34c1c540a5a39c62fe9ae2222a04c2d6c49c8d5807c4e55cd505e74d869650a47cce25a77e70703147ce9850f22da97059209736afa54f03b3b528d151b7e03a211b16138937f97b1c38434a463705995003396cb87a2eac0c4fde}
\pessHexLine{3d125ec0084e9715be8777c161767004fb5253c8c76282eab07dcac224e5855424f144f8f72ba45e43d3116cfa00bd15e81eb47ff78141fa49525979ce44a0da95826b32958bccd5799e398f15f4244d890581fec4838055a01799330adef4619400fd10ed4fbc98e1cf01e084551b7f22427a4ebcba03f7fb0deff68216408f14b9fdc75d9b05f17e1aadef865da106c03e07375912ea5c50492781d5a335a9}
\pessHexLine{1f566047c4f49c0ade8b79dc8b71f553857ae6e71d1080bd80175b4a59143a0bef63d3461bd21dfbd6baa34ec83db20337197dd17978763b3abd074dca3b374455a9251720c5855f33bcedda0cfd219531e37037cdc47c74ee55348f62463fc3c3d48bd778a58aebf5bb597b4df90ec490cfb6f27cf9e1773896ce07858ce6074d068ee8f68d26d6d04398832eff5ca55ad3c42daee16712edae2563101d6079}
\pessHexLine{9551d25107043b55bc5c86c0eb81f25e93214d9580191379417b308c93b595431e7913869da1f54b7dac06e407cf2b2b032f788cf3ce4981064becbc82f7d95817d1952c487c6ef335ad9f86edc0a3b1e9214adfa75ae8dace5c2beda760a31b2f5f36b22c1d961a6d646f8d1a6f75f30d9e5c69e65bb73a60825e47deff77c8fdd5a0e0ea6fcfbbb0bfe33c62f265dd4edf82ef5e6613a4c586672b86f0b857}
\pessHexLine{48c9894bde22154ec70ddc90a7dbe6e456cdcd014837582045b3d8da2be01a7e1c30ea7f408f237eb69eb9ff8b0dbb0cff430aec80dbaafb15e95541a7d69459d50c846bba7210dcda082f283754c237996c41071b62fbbbc41af28cbb33315e0c38e4036c28351f7bb4a06936ad0eba787ab6f74d6ee8f6a0394345c0458e950f13299e71db1c5abb99334779b890c4bd5e639298c333107adc032715e6ab83}
\pessHexLine{a11fb9d4dd9923b8fcf85b98818338092f3f7e6c3d87cb0f7f400bc16479d46a35246a2e4cd66b70af236e87c0ad19fd6a0df01e99f2647d1c8e97807ac64f1b81d4861b19b7ef0d3985a0d6d4a41b85574db5961a3a7abe0e37bc4fb93cf175038eca35f21b64bb82dd2c9701ec7ac36b87a8a367083b1d6b23ecfa733b1ded0d755368d4e39035ae7618611a06964ed999b025e9f75f7fee888873415bbb2c}
\pessHexLine{3333cdd60bbee5ed660a5bdfa7b58e1caaf87b2a69edfd081dd1c28b5e58cd255d370d505a56ad74bfbf7e8ed11e9ed9b19d5d57acabb968e1b21dc9893147e42f554ee8bb56113ebee01bc3df504b0304140000000800000021003850e7cfd6070000c718000058000000757073747265616d2f5175616e74756d416c672f436f6d706f6e656e74732f456e636f6465642f42697447617465732f576f72642f}
\pessHexLine{44697274792f436f6e6a756e6374696f6e2f43616e63656c6c6174696f6e2e6c65616eb558dd8edbc615bee7534c512091102eaddd200dbacda690d7ebc4c0224de2450dd450881139d2b22139326728af1c04e85590dc26b94f2fdb27e87d1e659f24df991f72a89fecda4d606321cd9c39bfdff9e68c1e1c45e772b5698ae5b566a36ccc4e26277f629fb5b9b8147c95b0695932b3a958239468d6224fa2cf}
\pessHexLine{4529b812396beb5c346cbae2d9b56027c9849545266a2518572c172a6b8a39a48a9a69ec2f8a52b0cb27e7179f3cbd48a269abaf65a34e3b5bec4af02a3a7a104595ccdb52445151ad64a319870b9fb5bcd66d352d97c9b9c4722d6aad928b3a93391c7a58e88fb8162a79269b3c7954347a03b1fa9f6d9de942d651f4e0e80fd11fd939af3351969cd6985c30decc0bddf066c3b25ef8e8a56cbe646b5eb642}
\pessHexLine{451119e34d512f4d0465a145c3cb509c65d71cf1cdc5423608bbce195f40881548d8a26894665772b190651135a2926ba198580b582ce07a457a7b7309bb820d884121eddc48a881fc0dcf74b9310e28d936998802fb740842f84ffb0fa54465e0946c1a91e95a28c594162b560b8144312da19f97c52b41e251d596ba388236dd481395d24d6bc35a34b26228738544538696945ff63c7f76fce798bdc86a49}
\pessHexLine{e9d6e2e6f4f8dd77df3bc29ff76789295ecd2ba1000811d6cc150a75b225fa8768e49550fa926f64ab7148523a56ade67360440957b635526f56be7ac43567a7ec6ab3125fb3af04a9a3149db287450df72ef95c94177e958421a5795142e213aebfee358d4a6312eb431fd8a8577ac6fce73123256302d091a94e58794290ab085b356251dcc4286b2e56027f6a6df6015d53600206ac204206cca9842155b9}
\pessHexLine{58b8e30156d94869a41afe511463b4a46c6b6dc31853bca8303c8c181b8d2e0ba513b9788c6ab5b5317d0389c780e3c8c4fe0e3b19b3b30f7dcc893596c0012b3c4e964233636f9c68fe25850763e384dc2ef2285a35c59a9c010c2abeeb6bfa0a29dc76f814aeb13d71b9bc5be1093b63809aa05ccf3738a1d0ebecf9cea9d9dd3ea836cb7692b63f17f774ce9e4ed09338758c0c9a4348f81de7fa636fbd75}
\pessHexLine{af9c77d197c2c2821686455d4955184bf7acab970fcc40ff355f0b36476d73e8e9ddfcc062b114f5525f77ced86270266b90ce739288ad53562e25df66ac55d42a5657a12eb5b7a25620c94f4d37c096d16f907528a9bd4420f08eb5fbbc5b9abd6dbc9f59e4a314c6213a96a22333ae5384fbb6cd61afc79c19276a53553805a2ae9770e4a04f1ef7c0660af9e62500d947e392009194afa8c5671eb63651dd}
\pessHexLine{2ed168205c172568214fc58bd8346f022a4809fb310b720bf72f80709b5c32be2843d2a9568088a7ff01098186b5bf53704fb488a59302d3821db5306c73a87fc40be34d5a2c166fd4ca21246d4fdf7ef3a32beeedb7ffb2e588efd30fdb9cd0d6b837f35dfbae363d04e42275d824829f6ffaed10b2e3430573197095a85c15baa2e162375237d855a90bc72d0209e58614402d657087af7087031055854477}
\pessHexLine{37fea8fb548a85b6d315f397b065789ffb512ffbc517c821c9835c9c30088d560722565b2813109855003123350ec5baac6718ec543f9e7cf0970fdd9239db7fb586faef3e005a19a0d74e41abeb8d2a32a0d38d43ae1dedd8b268cbf2c80e5218323194c015ba52b34289c1e4e3eed900d0390d7be774343586680e4c73944234b8c40107cb886b42f5048c67eef3e10561af78cbf07bf03ff2d0a58b7c0bb8}
\pessHexLine{2eb11042573fd57c299ed0de531ab95c978c688bbc9a6abf74fbd37f2631f38eddfef45f70149db0b70215d517ecb0e55fb1e8d59c75debdce8577d243c110ba2bc8a9696633a7c67d5f07198c03e23db3826082ef7be8dd9dc4df2b8dbf5d22df38950c16d11e362fe63b01b91634d6c1eb46d64ba2163b7ca7d06a13f8d774fb2ceba43edeac243a4315eecab37fffde1b00099aee98d6b96d108a3e66bb6b}
\pessHexLine{33233fdfa4bef791505e0e4685333631423fffcfa2c2ecd004eda520b1530f8a1ef048c48df64a5d26553b57ae087ea527664304e7964ea6310bbf3e8cd94eb5e8ea4f6d59e2ae501d58c2ddad559b8edb6f7e6804522a1e3dd162e614d851c69cfa5b4d84609c786a168c6136da136dcf26c8c671507be3115d153e1ddd2a31a5fbf4d2cfbfb038f0c372ded54b491a0f0cc043101eef8ebebb0a4d60f75438}
\pessHexLine{39a830a81bc506ac00bd48b5ff424f84d8a09c3ea53ccfed379bf3698e998eeb20c4ceb7202ddd6edc6fc7079e233e7316ca3b7dbf8733faf90357575798e1f9606a996c9d382c79bc2de98bed9b28c744818b96c8f50e38dd7ef76f4fb803505962102fdaaeb398fdbda06b62bc1feb65336d96be2256da0cc5e320c7bbad41631520e28090e29ff7777667cf3aeb5bddb5ddcb61b71eeee9bdbd3c0b5cdf33}
\pessHexLine{636df7cfba90adbaa45f43906afffd19827cd233a7777aecde46966e87f9ceed3b7547c3ac93909558f2c0b97d749d0e5d4a09187b3d3e776ffffbb98cb604ef0cde34ffb7fb034fbc9845d8e85eccb1439cf6e6ed5e6556971b327adf6d78833952831ddc0b07376738495a3c2966c73e9a1dc3dfcc7ee5f5b43d473e26bdaf3547ee1d188d7b0ee52e1dbff3a0b8c7e26f3a20f66fbcc16c58cbfa959d018c}
\pessHexLine{00b1d4842488e06bf32e5beacefde1eb2bf438f68a76f8e2eecbfe10397404db14f39642b8f3add5bd8fc257d1fe2715daec5e6f29f6664f273fbb79e7e3bb5e395dc0f67aec68a3e44af794616ae4321d32862b6e48168e2806e76df77b82e8efe58e1a5e87164873c80aa69d1c2944a2cecd9fd7f805f917504b0304140000000800000021004102fdbb56070000ff17000053000000757073747265616d2f}
\pessHexLine{5175616e74756d416c672f436f6d706f6e656e74732f456e636f6465642f42697447617465732f576f72642f44697274792f436f6e6a756e6374696f6e2f50726f6772616d2e6c65616ead58dd6e23b715be9fa738456f345d69d6bb691bc48d0378bd4eb1809b626327016a280235c39198ce90139263ad122cd0ab457a57240f905c264f90fb3c8a9f248787e468f46359de2e0cd81675cee1f9f9ce1f1f8f}
\pessHexLine{9233d52cb598cd2d0cf2149e1e3dfd2bbc6c0b7ec15993c16955017d694073c3f50d2fb2e4535e71667801ad2cb886d386e5730e4fb323a844cea5e1c00c14dce45a4c914a48b0f87d292a0e172fcece3fb93ccf92d3d6ce9536c7dd5d70c5599d8c1e2749ad8ab6e24922ea46690b0c5578d93269dbfab49a65670a8f2597d664e73257052af44cd8bf33cb4df685d245f65c68bb4432f9552b732b94ccce98}
\pessHexLine{cc795531f721491e8ffe90fc114e5157cb35ab205f51422e74de0a0b0b61e7c0f45458cdf412a64a6bb54053164aff3b49ae160ab9eaa6b57c74a5ca52556224e40dd768b961b25808f487819cae058e5f2cd109c821e48c44c00dab5a9e2557732e34942d5ac8bd2dc0bc2265251a034a564bf29d6a2dde0653ffc9a856e7bcafb813250c98b6692a815763806a7491d3bd6e2b2b46486bb5aa60e6fc04a5d2}
\pessHexLine{7d41df70ad469a9715276109121bab5bafc975f1c5930f86f0752e9573b1e5af8e9fbcf7de5f46f8ebfd71460193ace60641c0fb710ac1c1d8f8b0fc0b2fb9e2c65eb0255a834c4a7a1fb229e2c284ab931ba6059d7cfb9c5906c770b56cf86bf896fce3fc770ccf8444c32ed89457e7f1d411239565a2428a4f987dbd9234a8e84a3c5fd701062ba12710ff4fc109497beccd7c6944ce9ce0972d4222704786}
\pessHexLine{6c210a3b4f61a034cb2bf4ee31fc93fefb07dadf178436dc08ada48b0c1205f2ec85441c369a5bc2e76b07d0119c4a878476139ede61eeff2182a3c34500e110107c20305723b6032a33c03015bcec0bbb0c40c5acf75046952e8441afb85cba6c78be7249bae73bf45d02311de0d123b82e313e952304eff8b13b0d0499e6a491b7f2ca9505877ea7b7c17a60b9c41c88daf772a9c5d422c422d47a89b99e55}
\pessHexLine{786a3a530b57067a55802ac401766c3b28c067809fbd107f90a259c8f1309ecc812b491a2d6ec841bcae1944a2894b3cc49b32c28a1b179023f8d0c3118ee9aa0d7170124f4e6d3cbafdf1e7a3214419b73ffe02c7c777e8e1603f5da2e039c3db302179ddd8255ebb79cded7f7f82eb71470ee877ac2640e4f4990418f18df3f08973c84c9fea19f93aabb89c61355d111b2cecbeb45dc78b867dd2892a3f96}
\pessHexLine{eb2752546360d65f414254cd672caa3ee7ac805d56d2179d618779ab3392bfc214f46a3839a456270c29f402ae6fdffc8f6e1f27917e400c2e9213e2224747ae3433cbbade8c7f87fc89b1bcb9030003631925a92b75110f11c69963f4c8de1d69cf7c424c04a34bcb66fc05f6ef5797eece88d7c1fd1e4ae9322f31eddc159dd161396a34e15f4f44bc67b881f5704794eebcd8430779d2a94fc4c36d6b378e}
\pessHexLine{e8cef1a677a91c9df9fe37f10573e2daeb6e8ff6a93baff8bf9967ce8839987fb29321080eae692516e7628dd0d9899ddae2dfdf7e25dff5dae58c7b0511709385d07c82857e823f510ddfb5a329f8e59187d53044f7ff11f5c48b1abf9562ae08f7644dde9d5a93a8d6466c4357d919dd03da1a69362884f94a09eac9b7dffd8746a421fdc68fdf759dedf6cdf72bb461a7791eb9d6c0417c41eec1f0dacee2}
\pessHexLine{78e9ddc84bbb647ea0c81d79bb45ec83831cb58b50dfd82865dde8e8c1e1968dfd906c45af61187b2c7aab363f2885465d711a54b2b83f7244fd7c6ff8bcc0b7081ea9b05f7650f3dd20634729df335878b368aeba93c6ab970698c0460f10e5a1c8096606e07cf96527f060ec85a8dace03e086390977a11bf717c337aae86ea0b2a6e1b2d8e81b3b7c320e1236a7c20e7ceb8e5d0396e3cd71df35fef873b7}
\pessHexLine{bb61f0dece76acaa3d4d9f29556525436b5d9bc49d0be175fbe607cc8a36e72f2c35c403158f515ac3edb81bb8b6ae7e97d7c412bfa71cdfafa577b1ffe6813e5e47e8877ffb28e843e6f63b18d5b5508b68cdc2dda35bee73857b2a5ee886275cc75a2dfd48572d87fe41402af70862b5f0db98a2770d5ce085c4e905f715daeafd06e20bdcce1de45d0c79bb979bb8976c25baefa73dfaf541654023e22378}
\pessHexLine{9a3e3c2dfde41f07d8fdf5f28ed914eb6750f5c02abab588d061e31ea8a4ed8deeddac1980b82dd573fa91bde6d4eddc1f522bc84befa81c616fd9ee614132ce33bed8dfaf45baed409f511b8bc1c6b43cbc6fd82619a4f7c72e8f26548a1cc3a41065c935b6531e12e19c1c26db7aca35a8b2ff80141e17b06763a80d2c1c4210269a83306e27736f81965e23d69ec9dc367e6f2a84dd70dfcabb1feb71bb3c}
\pessHexLine{813fc39f606da9edd5ba3b62b7a34facaf9dbebb783ff6cf0dce2015b76a634b0d6f1beb874ea755a4b6175d57fcfc32db3d8984979f5e0ce2bb249b69ceddbb607855ec3d08315720a71cef1232af5a7ad622bb291af746427356d1febe2f169f61a14375cebc36d9a79127ce65218d5715bad16aa6594d45ab7b468bef64fb239b42efb92c0a2e5b19abdb470f2a6cddcc7268815b4dc8be967426454751ba}
\pessHexLine{d14b072dd0dbd6adbdf69df4ad490f00f61e929dc5204d12842afd7ac02becef504b030414000000080000002100973483c07c060000be12000048000000757073747265616d2f5175616e74756d416c672f436f6d706f6e656e74732f456e636f6465642f42697447617465732f576f72642f44697274792f5a65726f546573742e6c65616ead58cd6edc3610beeb29a6e8a1bbf5aeec38fd41dd3a8063bb85}
\pessHexLine{01376d1217096a180257a276994aa44c525e6f82003d15bdf701726d9fa0f73e8a9fa43324a595bceb9fa43d64619133c3f9f9e6e3309be3685f550b2da6330b837408db5bdb5fc0d33ae3c79c5531ec1505b84d039a1bae2f781647cf78c199e119d432e31af62a96ce386cc75b5088944bc38119c8b849b598a0949060713f170587e3a3fdc327cf0fe368afb633a5cd4e7b169c705646e3cd282a5556173c}
\pessHexLine{8a4459296d81a10b4f6b266d5dee15d3785fe1b2e4d29af850a62a43871e0bfb1db3dcc42f94cee203a1ed02c5e4ab5aa6562819ffa8d554a3f16873fc51f4311c16bc447da617304785f16bae15ba6bb99386b9b0330ad62a8dce333d115607d95fa2e80423c1a32c6e9132cc305466811262c1ce15a0b889c189cdd518bf20c55c8130805ec389ca73558851349f513ae6821248860cd4284579aa98a083d3}
\pessHexLine{65006098cce602938c965d605366859cc264111955eb94c34b9852069c6b065c44a8d384617c016acc6490a7cd89d25acd7d20bfc4d1138595aa6af41783918590dc18725bf3f3da79749abd78f0d508ce53a928d9965fee3c78f8f0f331fe7c7916bbd24956728370e0dd8a853261957c817e46ef4ed0b163b650b545258502259ecc269812e3cb1045174c0bb7f2e68059063b70b2a8f85b78c3c91c45bf03}
\pessHexLine{8f85c4ca1cb3092f0e9b55124629cb4481124f987dbbb43428dc91b8def701064ba3bbd0fc3d043232eca857b385112923c34f6b2c6dd06e14622ca79d0d61a034c3241a14fbc1fdf53dc6df3584315c08ad24c1108582787c242dd795e6965106de125ec7b027812f01db4505551c72a5815f70c2271ddec3e2c8637909e17ec5012b96f1bc5ddd93996b23f4e858a085017d3daf78dac9c8ce6e0420729719}
\pessHexLine{d8852d029684d31c0b519038f80c9fa1cf08e78c5ab1d389de7c11ea4ed1519f50f10b6c3f0fbfb14052a938fe606e5c8805394371320f6ccc508655b07c2502aaeafd42f06df0b2eb106c6caca662b93558a3328c35e5de2059555a5c386779593270f9c0c0ad564542ac30e0656517e85693384489b1a4b0e3108b6ea157d0536c0ef772bbc1e74e3afb0203677a03b62944a2068cb29e1012701d3f585515}
\pessHexLine{0b78ac5411f3f344e439fd8bcb4ae39e9ec3e98af904c5acae39c99d9135246424313472da75730457bffd8125a9537e7064f9c81f8104735d1fb16bf03b4546c2af7ffec68b850cc0d5bb3f73a18d1d51ef2b995dbdfb0b0804974d46126250d359435d7ec9524405e9f597bc0d7f80b78f1708728f71625e064f0c8bb0356af6e1011ebc4425ae8e7d4b757b2e153aad89d3674c4eb9f1e92072c53a1077f6}
\pessHexLine{48d7f765db74d8850eb11e22d7a196e09d52ad074503e298443cae6f00eab0018bd3739d7a7fd4b856f69bb10f27ce0b510541d7d0c1bb00afc92254e63ab843791154d7fd1c81b09c8051f0dc7abd33e7ab4f280cae33c9d005ddf640e284c9722be8129738488f561b2f04db9e74975f7e12ea38e611b396c97cc9c20903bc6ae24a9944e589e489632a6726d4e43a45acb65b2098f518b8b18c8335e85847}
\pessHexLine{55de8b61b7e00d4a329ee21c0283abdf7ff54d366a6ecad85b8a698c713bc378ca978c943304c5926efe4f86e98690e099213ba3e06cabc9cfcfda93f18ec0ae4db05fa7fa13baa75cfb37b4e1a17a9fc0bef9fa513866490705e203adc3cbcd30c2b554708963aca380fee5d4a7021a62352f99903464a40ae720442a8d51ab8cd0de621f4609cb4bf0464ef8b04207fdf7a6896ebfb5ce8d564348b08a78ef}
\pessHexLine{dfb2e33c584b9ca39bfbe91ab0d6e2c75458df253bac3a401122b0ca92da1b937420cc2b85f8ba7d2ce8a729e46f90d76176abe8498536761ff5e691c48bf78e09cd4e6ac10c1a22cfe2929749380e5badb1391cae4b63904b9a8540889ee2ee16bf8d583a17676a6b6c9476aaeb4caf957f886127b042bce66bdb0699cddf9bdc3f1bf0181cef6f6d93d69cef8d9fa4a0d3f67d7fc6cf9add66046cead0061c}
\pessHexLine{dc7221b6237e33c3dfdc5743e88cf1dde286ae79f49f5bedfecd16c6da36a42625ae8e8e109f1397ac46d77b89ec76231a3a276ea195c10d8415f63d228e3ad3bcc759070fae0b52554b3fdfdbded8d5581fd36365393cd283fe3630145c4e517be70eefe320d7b0e2367cdabd1a37561f390f7cba3f4341ffb8bcdf14e4a8671dffad8e20cec0a8c705671d239ebfee6569759819b9075188bac7a7d0db093d}
\pessHexLine{dff7a2afacf26f65a3ba7e2e0ab9bd7332f213962af99445113ae47edee3bf0efe05504b030414000000080000002100df09ac87c5080000542300004e000000757073747265616d2f5175616e74756d416c672f436f6d706f6e656e74732f456e636f6465642f42697447617465732f576f72642f4f6e6544697274792f436f6e6a756e6374696f6e2e6c65616ebd59cd6ee4c611bef329ca08600cbd14772d}
\pessHexLine{1b41a06416d0ca5a630179fdb30a0cc410080ed9336a9bd3a4bb4969c78b05720a926b9e2087bc83ef7e947d9254f50fd9e490a3d1488e016b25767775d557555f55773f3d0aceca6a23f9eaba865916c2f1b3e33fc2b74dce2e585ac5705a14a0071548a698bc61791c7cc70a962a9643237226e1b44ab36b06c7f1332878c68462902ac899ca245fe02c2ea0c6f1252f185cbc3a3b7ffde63c0e4e9bfaba94}
\pessHexLine{eaa4dd0b2e59ba0e8e9e06c1bacc9b8205015f57a5ac214515be6d525137ebd362159f95f8593051abf85c64658e0abde0f59769cd54fc7d29f3f86bc1bee0b2dec46f9ac545ba299b5a3d58949173a81823e36f4c96974c3d50ca59297e6c4456f352c4dfc8722511b4471378968a8c15454a7f1c20d508fc46b29c67f8e10009f4f34dc5b2fd979e719935bc0e82a7471f057f8097652321cdea262d20eb2c}
\pessHexLine{830c2529b8e5f535a0008ae5ba443d2127956141022e31460b5e33894b0bae6ae00a5e46f065a47fc6708e510eaa599028274001c7cca819699bca0d6d59cbb20856b26caa0854a923bf9225e60dfe6381416d3a9c21adaa82a3a4da4c5e36289e19eb0255e3f4182e75fa08542cb5e65ca762856b4a516cf42a8cceaaa96161fef22d2f9784625062166b09564515c36b867060fed20af6160da7e1db52fe44}
\pessHexLine{788028cdc8b6710bb25930b408555e30f805033b860b2656886e56368220c195d60d48166b7419495891f1846dac135da46ba6903c98ef63eb580c897e0eda140c448913d6686cba403e514c5b190437a9e4facbbb2fd23a8513b8dc54ec3dbcd34872b1c22f2fd07e897216ac38775f6932ce72a0e0acd769fdbe93362bf4b6f8bdaf07cc3ac17370bf872dbaa127a2bade28f47b014476089e95e016c5b73c}
\pessHexLine{afaf439821ca59c14887aff56f5f210e8527086db9e1b21484264eb2d3e357025d87b155eb707a1f0495e4370474ceb4eb5f90bbdee94dac7930d32e3c819748cd66e0c33ffe0d1df29e41331d823897900a09c5b2444be601a0fc8ce768df877ffe1d393e676f232b58ff11c62b5683593d875a362cec54c39058a74eb96459f0ea600d5111801986176d77326144ce974b260d6e9eba66153a4032f8f0afff}
\pessHexLine{f4d5a7af56fa100387aa9e6ef78eb5157a668806f7a6d8f573cc4f14789dde30b8498b067d3dd39bf98686340fe56954927299901e09729635d1d7d137cc7ed15be1260a19d4d0c30f5695c8ee79455c79a439a56324c9d2dc646d4b1405ed275d4483a6b418306f29ae965caaba65fac9286961306914eb65e41ba3e67e8aa8354a99d40419a014f9fd5531eb4674d13a3af2727c4fce507da66c4b07a422ef}
\pessHexLine{0a02cdee38939ca7faa8e94a47c482f0a27a9f61e4fdb7e30dfc7241c567e64aa117c63aeb663e946d8b63bc15c68b52caf296e5a722d7fb7466197ba7edb215646f5b8cbc4732c608dbd31a5de35da5f6aa8bb549d9f26a6a90440769ed39950de26b5de1742ab4b62cd282963cd41adf33469491f4e4493fe8fa639a620e583a64d37e40247e0f3069d130590cdded8c3085e867cceb1a2dbbcdf4f4ef3557}
\pessHexLine{b7e5f4088ee1091c23216ac97d3bbb9cedf32335441b9db631fb394182a3ffe37525714cdec20fae91beb0c00c154a7015d51b5a160d6131b3138c93ab3e4bf6558aa0654d53e65aa1ece7ab21f283e87d04e827f261127b337f0bfc4ffbe0f7a50fe1fff863e71dca90ae7a87bf936386a8759e89b4be7a1fa4237fd5c0670343ee709a97263a8d1255b3ea9e0e72a91fd35ac30613a91bbadec782df96b897}
\pessHexLine{d4277848ef9513ba67b0147d724786da69f3de2628482e0b94d4886559e47e29ea6936eeca21116be8a21d941359655bd83dfa7a5cdcb778712fe08d76760666c6b211a626c0fc394ca489191f49133d10eee5b189c41ebaccad1b38cdb7f570afeda02bcf6d23c5a5852221d34ddb3eeaadf1889ef9b8f5bbe5dd2940d4e31f1586cda4273768bd691a6bf4660bbde117adba70f5ea959e657a67e4d7cd7aed}
\pessHexLine{5ae8dd0018980e86c02cff3d40f0027b270cd680fb0331c88a3d4361ab4bbf3316c68bd4240e5d3b7f583498f507a3b06f3c4ce1b02b201e8ac40121714f345a2e52099d1feeee2aa77b8f5163bb1666eccea167454c07b2a90b88bd3a19afbf186b412218768af7ea42000f9078061b628f4b48b8355763ed9d48bd2b416b1057dd1d267b9bb1aa86a5bdb0b3b5e32dfe69eefe60e4ee0f0f3ec675bda3cfe3}
\pessHexLine{56e6fea96ab436f3251ce4c9b670a3c102a672080f876ad848e10931d3ab1314a58ff0ade3fcbe7aa43f1bb40ce3e17c47ca1a1de83f2fca7a3845db802618ad4ce4d1b0758db69aaaa8d56ed2b2abd6f883fba281c9c3b668b46d0a7dd6daa92066c934fafe48c75707f9a4b371745557d7c2a9191ee7875bd226cb643839c597d7dee3195f25bdd8a156afe7bd68c0c057db4136762072fc3272975299a725}
\pessHexLine{ec62957d515857054330914f8eb8a8dcfd35d28f7fda35cf1393f422595af05f765eb168cdff2a386961df76e2efdc3277dfe2ceb36daa587535fdb4d7edee3e7d171f85e05daa075ed05bb679feffa3287b89d4dae4c0d2148008ade41b62e76df37acf0273dfa0b0577947f97874d0d4013363abf331b76c4961de7bded5292fdcb389b92c6f16eda349ff4032f56842229cebdbd55ba797d8ee382797e85d}
\pessHexLine{e7f0cca0fba981f173f8c40cb864596c922c551438ebaadea03e6e198efdf6ab9f1e779c9c22c014a1e429d8b236d2227d1968954a141a82f961f8f530d1e60d5ecb36f96b1a85c172cd9b1e5d1a7f59681298a11fe2aa54f4702058424f73466468d2fd5ccbf412bde83ddb2d4a7a20cdb2464a740f3d302e81d1bba7bd3676ca1f696ab6a13099ee56f61dc9be2b3c5b9fdb6c3a460fcf66dcdea48f5c368e}
\pessHexLine{85c4d4cd2426ff938eb7b9bbd21eb9451b953a353b0cbb3e73bacafbc1b35ddf7ba53d1ae41c4547b966abb463f0eda756fd824dec5d70c152e9fcdc50a0c28f0d0eea5e518c3d68dce1d0c4bc8b3ed4a7b4ee4f0864f7f66a41a3f236b6ef95bb5571837a85fd3dd18f67ee6adc4eac5259735d9870a69e90749fdcbee4a60a4b20fce5cfcfbddf2cc2e818fde31e4fd4ff03504b0304140000000800000021}
\pessHexLine{00d4cba86186060000ee13000049000000757073747265616d2f5175616e74756d416c672f436f6d706f6e656e74732f456e636f6465642f42697447617465732f576f72642f4f6e6544697274792f4c61796f75742e6c65616ead58cd6e1b3710beef534cd18b844aebd8419bc6a80b38895b043012a43510a0866150bb94c464456e48ae6d2108d05391dc7b4f0f05da3e41ef7d143f493f92fb43492ba736}
\pessHexLine{2a043244ce0cbf99f96686ccce3879accaa516b3b9a54136a4bd7b7b5fd18b2ae7c79c95291d1605f94d439a1bae2f789e263ff08233c373aa64ce351d962c9b73da4bef5121322e0d276628e726d362022921c9627f2a0a4ec74f1f1f3dfbf1284d0e2b3b57daecb767d109678b64bc93240b9557054f12b12895b6c400e145c5a4ad1687c52c7dacb02cb9b4263d9299ca01e891b0df33cb4dfa52e93c7d22}
\pessHexLine{b45da63f71ad4eb8b149b233fe2cf99c1eb182c90c68caf9d2888c15942969b52a0c5d0a3b279824a627c26aa69734515aab4b486321494e80be95669a532e2e44ee3db38aeca522c9992e96c4df54303cd3aa2a4d4a47084bf841199354199e940c0ea9a98f87c2977691b2dc39ea8ebd54fab50b17a411e2059c74ab38fa5525332b9484a1a24893e71287391b86c3225cc74f0092564c85031da1474ab821}
\pessHexLine{55590301afd37922f3c403a96c59d9944ee6c210feb5112a0b9679143455daeb5a359b218b990b6551300fa9d44266a244c64ebfdf7d30a292955ca7965fedef3df87abcf7f0fe993bc9ab2faac28a710dc001315657deb1e4347fb9fb70446f32a95c269dfaeefdfb5f8ef1f5e02cf5bc906cc10db8c6633ad41c00057cf621a5b0b280436c52b80005f3c905d3c2afbc7dc22ca37d3a5996fc1dbde54e5fc8}
\pessHexLine{19561e0989701fb3092f8e9a5527fcce71684c879975d9cd85b170d892519506964b81c21879fe205b336e47dedd2d7c72d229c19be07905323d97dc53f6982d91091461939f7d7ac6ec902e41139e5073de3e393fa9c5dd8843222412125d505a396c7b766ddb0cd6cf857ce52276e1cef9ae265dfab45d1c4c2b0982e6fc8a0ebea541504a1dcdfce23075fe0d3b7301d1b974e6aedfff1ca446db14e9fac3}
\pessHexLine{6f0d1bddefce8e837e2b2b4ea1b1e1956324ede6c68111c756d31213683541ef685084cced6fa4b223d7411beb619bb161e095eb2e85638ea6392ba6ae02b3b9325ca2636ae37886da61165f9ac7d55b18d777c029a9885f8167c12f47ae9c4f83f24b91a3b76d50caff71a0ba9d2f6877483bb4d761d27cc184046294b432464cd064cc02fd07407d576b8f429129997feaac76631c636be99ba08f5ca09511}
\pessHexLine{1adf02beb8dd73d72f85ef329b769159eab304576240ed72840068264bc72e8c18542a1c3b8d544691d53357560b3e63ebf8bcc87940395118847d9ef7a1bbfef0fb26904a4e559147f2ddb1bef5a08d63e26e7060c15e73f416988fc685a9266e4a18b00915cb5a558ca946d1672ef831a9e76270c53832838ac07e7f056913ef3dbfdaebd7fb3f68d7eff6461fdbde407fcac6b5e14fa8f66e8feb63fbecde}
\pessHexLine{29d16df53cf58d6e10fa1dfa2126f3a0e794e1b0de8c8e85b5eb8f7f7acdf48215232aecb99a9ed7df3cf4ab5498635b9b5ca1526bf9fae35f4954627d80fa62b21d517fbd44387db828702780410c3bb4dd66579a1058afd66828d561f59e34ad2534b67035d29ce5e86661b882aaf1500bc375b5a5b9b9f5df52d233e8421c42bf4ea3f13188f21d46490736047805ad8ddb6383bd1f73d0de04bd356db741}
\pessHexLine{1db3a2811db527d8b8e540afcf68031d4ff5b69884438b544d6d781a846b6f52f3022a7804f8d25b411c21599107ebaa200e5f66fa50cf62506b3406c696abc3e62858e2574882134d31096b934d28da0cdc2d165d02ef108c1ee71c482c77f67ba3e3ee50ac2cd1b06aa7f03b9b3339e35b469e43e0ed1e6c11f0e8bc046b23d4b6bc35d27421c37d69e09dbba9d67c950f82fb9fa077105da7993b21babc6d}
\pessHexLine{86dedbae255623ffff85bb0eef1d03b9da30bd91ba5f4673fce88263402b58c053a3eb187870002eda8a0a44ae1f776e62376f3177f72a7916de77cd03b31de2b553103b17d329a26fdd4565dfbf5edaa0c737e7cd5e52931bef170ada0784170a887efdcbaff5f4edb3b0de297af4dbe9bd05c37a7d6d9a6832de3e1895c6af7ffeae2900b7a11e664d68046ed0c5b55c4bf4b4795c017a05373bab1b60fe50}
\pessHexLine{1d4e6d86e9a86e30d80f921ec764799e31032e36136dbf6b5cf44def05d8a9c17cf0204cc8b52b4430158078594fba6e10c567f45eb27172ef15aa0970f8dc38fbef30ffdb3b4012a91bdc5833cbfd11f5848dbdedc73fea9c6da2d098c3bb0dfeaf5c936e6baf2e94f0b9a98b1d34c369256cebed3a7c727ff53c8d809df506c589b1952b2a8838f27e9d51655c7a9b90250947b4d6dfa7580b1b37fce7c8bf}
\pessHexLine{504b03041400000008000000210000f927a4e0070000cf1900004f000000757073747265616d2f5175616e74756d416c672f436f6d706f6e656e74732f456e636f6465642f42697447617465732f576f72642f4f6e6544697274792f4d756c7469436f6e74726f6c2e6c65616ebd58dd6e1b3716be9fa7388b02c5cc469ec84e512c847501db758b02de044dbc68b14120503394c49422559263474d03f4aa68}
\pessHexLine{6f8bdeb7170576f709f67e1fc54fb2e7909c3f6994d831b0022c6b868787e7e73b7f7c78909ce9f5c688c5d2415a6470343efa18beac4a7ec1d93a871329c12f5a30dc7273c5cb3c79ca2567969750a9921b3859b362c9e1281f831405579603b350725b1831432aa1c0e1fa5c480e175f9c9d3f7e769e2727955b6a6327cd5970c9d92a397898242b5d5692278958adb571c050842f2ba65cb53a918bfc4ce3}
\pessHexLine{6bc595b3f9b92a7489029d0af73973dce65f6953e64f14ff5418b7414af5b25285135add9bd705dbe8cabd079b536645f11efbe8fbd99adf61eb993045255c923c3cf853f2019c4bbec2756636b0aaa413078556ce68095fc3b5704bc0dde452a70dba889999708668afb5f90666c4e61fdce8912763aa0477ad2172b050a18b69e1eb119c3d7e7209dac0a59ecfb514b040b9892f8aeec415979b3cb9606681}
\pessHexLine{30a9cfb7dc050e040a56b88a499831c95481827c3682cf47fe9be8ad3395f75f0e974b9e78de525847db2c4a00fc8aa3cc3c580081b6aedca8d6cafa03f82bc78dc2236ac5489b84aca911d782566ab5465ed12562570ac59901de9a5072b5704b2f06d8156d2f30026c526a50da81d355b1f4e7f963ae85e1b9c7b2622bb4052b78d779d163e8eb3eca22c812a5916085bab019868ce501c2c91533c2bf79fd}
\pessHexLine{29730c2670b959f337f0daab2fd402df9ca24206f9ccb83cafdf12f11b42c5019ca066680ed4b9a35ac7aa2e1ab476d5b528496954a4e4734f68f190d70d0e26f098b93770f3e32fd0d701d256a863a87f672d82704b02f8b9a073d31aec2d252e7e0fe311c8c0eef813789ebf8a4f39fea1715e789ac33e4d41de48239dd59529784e4e1f67fdcd5b34d3f0768a981e6781f1519fb18bf81ee63df0f670eb44}
\pessHexLine{af2e403aaf14584405b14d671bcc938528399a321de3d767982c8f32b8f9f97762b025a4502f435479065956b3dcafcafeb5c3a866e39107f0a8ab71dc5707a64f4a5e5ebde20b9675d1b80d8778263ede0d1459cb335d2f37983711a85420d09c9143bd29f7c844f5b46185f4a87ce27ffd0d034b761861705c09a315811d892279fe85c230581bee1885568c8e4b9f2e30b500459fe418167566613e04e115}
\pessHexLine{562c1fe5455b5a30eb38ed5f46643551d4460f06db8a85f8995ac7d7905a475137f1c199c1c47bb28e829c487c60442784c00b5b8ea3d3c51c6e7efa010f2ff9abd110fefc4a962fb8ab770266531eb70349acfa08cde752ac23319798a0a390c730dbe0369ff05abc5011f108fa0eeb0422c6335e32042766474c6de49346c288ecf15d24c583a3b01432810d0213f9e45c8ad538bcf224c592a905dfafcd31}
\pessHexLine{4c3d9db986e79800a7fcdba9e473574b1a22c15645d1aa17151a567a5bed1dc5d36dcd0fefa239c6ff8fbf368e82e19c3364afe0a8f069caa736cdbbfffe87d08a72afa99953ae7346007e7c0fe3bd5b3a56ef68ee13daa476128c499667d5cc62a8621ce9e031984637848fc5ce866111971b784efb5f605340b9a12f5b746d8a787f97196e8be8acc1431022cad001c35e38ec07c42e24de0d8aa3fb80e2d6}
\pessHexLine{b0b8f9e99fc3f5e95d081ac6d05b5154e3e8e6b77f35501a35d039bcf9eddf7d3e263042f2b930167b376c76b42a916e07679806849a06f3efae21af70b2e733bc1478b701727b647df8e1bb2cd839f17d60d803e2a9d632c75694d214b9652ae6f311f4e03904d0a8e550e18e45a7a9de51665ff5ce7dadd228b5a9bbf1baea511b0bdf70be468b3bdb56c52b262b3e422f14b2f2e5bc1d1f4a2af7be09de29}
\pessHexLine{7c68aba99e775a9054cfc24489e1d0b6c4bd1e10415ea2f6dc84f2ddb7aa178f3aa59a8f7f930d17d786865c96dea6d4927f7abbfae5906a495bd1c92d768ddd75d2011c694cae27b5493452badf85361668b5ace144d13197ddce240e32336d8cbe26f7d4138db0ed244709893a25a636e820e10493e23bdfe55018ae84e53b8e213ed386c1a0f5a2d4deaf7732e0f6c6da8609f436ec82a3b3b1fbbba5c8ed}
\pessHexLine{66b51a00f2d654d7354e17b268251a41394dd7d82c62dc3576c53061185d336c3fe56efb161ae97de64abbf9bd696ca315df9eec6f6bd3646ff6dfa91cb7b0f35e36c95b478b78d4b60f2edb91be336116e16602fd40606c06730a1134f1811fdbb72e29581cfbb7acdf700806fd3b021c0f88371ff9d37ab599335a9bae8d5e18b6f2666d868b7a7ae89aa89eaa3a83436f740bf5f293ff5f039e0537369ad4}
\pessHexLine{362055a668af857946d97d47a9b437fa1c7715ca7a1a7723bccd68c1a1a75cea6b14d570ded69acec58dbf37a00526948597153e85f9c8d01d10965bf2c2d665c38e57c3e50ae1325cada4e1dfa43df1aff0286bf3bfdf95875d68d5c3db8e283ea1be7fab1fb7dfaf396c980c96705f9edb5092f1e6ccb3a52b331f3498abc8c6e1466e2d7049cf81b362d95ea3edcb5eada53d6b822dfd9bc0232ca47fec24}
\pessHexLine{ac417b47e98fe0cf9052f3e43baeaf68d66d5539c0651a033cc60f03983fa20d7b88b30c1e3481414c43afb6437838cc751f759665b7c64630fd3dd05133b8273e5a36776df2a283bc4b03862ec23d665c98e94a95217a07ae016382a4eb0b7fbdd9bd02b4fb8024f99ea82434fd055dd3b95e6ac374b6897dfc509cc7d6a7e9aeb69343bc5cf20fa119ae2d86dbfcc4358c693afd31732820f152da4d17914b}
\pessHexLine{7335301c23f140fff0a273cb1112e0e4f86dce2003057fd4670c51bdf046f7fc3a0a251c8715fabac3d5f1ff00504b0304140000000800000021001bcc000c54080000401d00004c000000757073747265616d2f5175616e74756d416c672f436f6d706f6e656e74732f456e636f6465642f42697447617465732f576f72642f4f6e6544697274792f5265736f75726365732e6c65616ed559dd6e1cb715bedf}
\pessHexLine{a738452fbadbacc692ec16c5363220cb4a5040b6e35a408a1ac6823bcbdd65317f2139ab6c6203b94c9e22bde8450bf4bef779143d49cf39246738a35959967ad30096650ef99dbfeffc907974303a2bab9d56eb8d85713a81e3c3e3dfc3eb7a292fa4a81238cd32e08f06b434526fe53219fd59665218b984ba584a0da7954837128e9343c8542a0b234118584a936ab5c05daa008bdf572a9370f1a7b3f397}
\pessHexLine{6fce93d1696d37a536b346165c4a918f0e1e8d4679b9ac33391aa9bc2ab505812abcae4561ebfc345b2767252e17b2b026392fd272890a3d53f64b61a549be2ef5327955c8e74adb5df2a2ceac3a2b0babcbecc16088f3b7ba48ad2a8b0763bda917176257d6d63c18cae1dc17c661fc55eaf2529a07a2440e4abed2e55a6334ef09f80085e8e79b4aa6e1e80b6137995a24cf8515c985323679268c4a47a347}
\pessHexLine{07bf1afd1acebf15a905a4738e7042ef88e465ad5369a05c316b51d0c1920c843462c0e8123f09adec269756a5f8ad2e2c28030665ab9562d62f6525f14761b31da1890231944e6b651338df4a94b6466d473e3d50915a64b028b52eaff07c240e4cbd48d109862408b82c57ab325309a0cb8dfca67612106394292b3581884c142982184c4c4a26d86046561a753392f70a1b6020a734a9307395dd4de16a83}
\pessHexLine{693afa0e23800a2fc97cd28452882a80154e5ba583be46156bc4ff0bef3e7bf9ea925c884eb06a8b92124ee842e4b826521947d1870e23c741c75d25aee4556dc502018df49edea29b79e57b8a21cce07257c90ff0bda4f3281c579ea90263772116323b0fabb4f9437b785c6a916618d619bce2df5ea0f06c12eb1658e7532a128c566778f0a5b01f609cf167fc67773f8c5b854e20fc3e013a8b622aadb618}
\pessHexLine{6c40a6e5024b612132a2ea5c6e317a301b01fee7a193e6eb24719f83ee2790106320b13e742869b1c3b37581ff5cb6b0b86430a2163effe353d0abac2f1f63c5e9e2c58f197506217922f5c715957d5291c90ad73ffe085ecd0032f1ead3f7bb2a5c2e9849d73fff93d2e4db292979fdf3bfe83b27692ef379b9faa248f20abc06786ac012835a5ca974132c710c22630807c6374d9a385f633a850498a1553f}
\pessHexLine{b4e67988e95d0cf260f7f25f94e06fbc1541f67d5c6ab0e261ba6276bf1d409eb67e151595a568c1a5b02d8b290b6dd6354ad646be032c165110526cfd262cc015d6c0d6caf718901cd57f1f1df8e53f20b9cc462e67133a5bb0c461bcd68ebce04ff4f32438c179f02ed858e70fe074b8aa525d43161ae735aac1aef6ff0605f8421a3071ded9627701ac668e7701f0f4ae99e488b29f0d7dc0fb5060b19bbb}
\pessHexLine{e0c8bcc28635e3e283db0f9da7f415bced8b998222ef7e33cfe4caba73bd7837c98ad9d7c9cf8636dd24fd94d8ddaa919b4959a529700b8e460cde7a4353cfcd1ed523fd1c5d574a1be6aa440a2cf96443a45e41e96a0d732c1cdd8877374c5c5c59c027e1f266a6c8aa2ec80339a0010b9cae4f9ec2ad227973731c01a2023aa7bf98040e6ce2f5f3868fd03937da5edb10c39019be702ab5334f268b353ad3}
\pessHexLine{cf49cdc881c8c6ea9aa3348da7209e819cfc8c6a73a903f729adaa7a812308de1a56bce58c07aa71337a70f79db8bf908568af5ab583c9e7f0989428e0086739e32ac831fc16c663dcd5827c06471378845f0ef00fa6457c069ef0fec1bde8b6cfbc87c7b1d88361eca308bb094c2be3a3c727d8a3a2e9a3eb837802e90668df0412ce4f5c0469728da3b22a354e80c28db0261e45a3b138cc9151055c33233d}
\pessHexLine{09662194bc9af8d5932894ad15fd6265729aef679d68b6e521c6f5d288d8ee10ff9cb652bad58cbfbefb285426f41a0744f42dea4d0b4569e76b7f7c3284ee2a53033f3898847ce87407276a866cbdfee91f6d601ed2366231c0f80f1c1e3a8837c686bb0c03e36e7da56980572671c96d0a633bf5e296e666ec4d49f6f4d96050a7dade8074c2ee85f97fa6678f7ceb763b11da5e9573ba0305fa1dffcfe8b7}
\pessHexLine{beefa8e278d3a43c110757df035f3cb1e595b95c0b5e31759ab61b4f9eb2a8e1e343007b21f68344304df9fed41928548580d757c13360288b7b611e2f76ce98c9c0647bd956ebe6aa4f0d18f5e3170c96e287dbee8304977b6cd761c265a1e6467d77cb772191e340a70de4a26a6f605d664ce0c4fb867da9253d409079e39b2d0309dabb753534c2a284b63004d5e5803257ab15464413d1c23852eab613f0}
\pessHexLine{01df0150c969a799f98ea148b873cbd0348c57573a34f593d5e00d16a18767e34e27eaa7693bde91a3d97027c385dcbd1c5da925965af72063b02f9981a6ed8a8ec855b6db13d77edfbe43c0e2f9a71973defaf8b874785d2f94758d91a79eee91a3ee9114bb6db4f7416cf85851710979ef9212f2796f41216a75468436777bb343fbe19d3fbb8f18668019ede9b60af88740d5a540e51e62f9f92fae05744b}
\pessHexLine{ef4c8175a1ec810b382edacd0dc278a4397fc596b0d9190c11cd6d1c6edfb942e348989fa128b494f228fc36d34074ef33bea720fb4456e3afcb73d2eab9134b97a339c5e2a82d20b7cc98149021d9f301f039b9a05f095af7f2bc599000b555434fac069dbcc57c2b6bcd6fa11649ee73327e99e89758d67c6e375a4adf5f9d2d8f31559e90213c5bf6f7b39478fb13caacc3663fa9fd852e739c39b6d1036e}
\pessHexLine{595c09bd74337e7b910b3700d572245385147a5055a42381767ac1ef067bc140604ee00fbd2bd0e3367dd97f95d056f1f30c2e338be6ed523847b9be11c5dacf545f73318cee526e2aea2d9fb4bfd20c1b403d4df64df94daea199bffc3bbea370ea7a359acbe6903e7b6f9b7b3637d74d021c34a57bc78c10f7edc62b251e980727b3e0af4aa3e8951e0ddba7f5f54f7f87c3263e00cbe89ed09e71252c0c5c}
\pessHexLine{2cc0e91149d86bc66d22a24353d827ef46d1ed18d7bfb375f4222007c32f21fdf70e199e486ef9bf16ff05504b03041400000008000000210094a21a1146070000aa1d00004d000000757073747265616d2f5175616e74756d416c672f436f6d706f6e656e74732f456e636f6465642f42697447617465732f576f72642f4f6e6544697274792f5375624c61796f7574732e6c65616eb559dd6adc4614bed753}
\pessHexLine{9cd29b15b1e5d8855eb838c176dc120829690c81862066a5d95d2592663b335a67098142a1a4b7a5f7e945a1ed13f4be8fe227e99939fa196925edda717de1c8a399f3fb9d73be510ef6bd73b15ccb64bed030897c38ba7ff4253c2b62fe84b36500a7690af6a502c915972b1e07de773ce54cf1188a3ce6124e972c5a70380aee439a443c571c988298ab482653dc95e4a0f1fd2c49393c797c7ef1f4f945e0}
\pessHexLine{9d167a21a43aae75c1256799b77fe07999888b947b5e922d85d4c0d0846705cb75919da6f3e05ce072ce73ad828b3c12311a7496e86f98e62a7821641c7c9bf34789d4ebe0095b8b42df560cc9f89e4b71c995f6bc83fdcfbccfe1f24ac072b15649c4528844febac8239d881c54314dad3e056ac16492cf01c5436ca4c034410197360652e9d639cde49ce3211321fe567399a3e02b21df98437b7095e885d9}
\pessHexLine{afa5485519492f356724cca52896c0f218a6424a7185a1d6dc38cba45559ed0795a1f3d581008c218aa3d0d873b5cf12a31a3d5816a8b8d62948466512cc449a5a5dd3b52bdcb3c2f71c7354d79a9914993de2da1fc09940179bf07905e2c70a66190229d2055ac52945180e44a1d51171a993d91af88aa37cc97f28f0558c7e2d996426b20145bc0acdbe75c08d3ce222e51922c06e37f0d6c24837a6b62df7}
\pessHexLine{4c16d03684b52a32935ab42f91b06269817081a702581c27460cda5ac343ad15ca814419ec8908a185b563009ea3670a8b86bb802c5188206cc3b844b1970bdc90616ed834b5f933ea3c6f8558b32bef1e31cde0182ed74bfe1eded98819538fe10c132b51ce94a717d5aad98cbbea2c1fc353a6df37d226940d5c6fdb019346f00954cf7e0d17dff3963259a1afd8006684f7e7a29011bfc00cad8c5ccc3d8a}
\pessHexLine{fd02ae7ff9a33906c71ee0cfd788d8893df422895de4efc311dc83231f4ffd34b80ba59ca01804f2b9c8e71226e85380c80a313b61c4f288a73099b2d43cc5e19539ab088c7e70d8b19c0ae4a6a6d3a90ddb0f3bb6f76ebb07871b0e608d2dd88ac3522884173e60d0873c380a0ebf0291f139eb4b0262eacd636cd76f07fdb05e4c12bbe7783413be5f6de873a474e2fae35f56568055b207a90ec52c2c7f73}
\pessHexLine{a037897aa247dc4187ae3ffedd97965b3933949bc69b6148dd8533472d67b0f564ac939a30c95f9bba5ef1ad602b9b58f0b839d1493369368099aef14c6204a0d699a6796edb2baef3b7d8628dfb014e1f64000677a7728ee28a1cb6c6cf8793075047c6b742fdae939d9c7d9a975d00dcb99bbd20e8f5f2607f1f9aa15e4e2a77c2e024a3d18a74c9b6cc1a766682f54efe9a2f048093a269a1c5b4eabfe321}
\pessHexLine{abf8ca78b71e2c6cb85a7069e2a56ce333a710fa4d8c300e3418022b01875529cb6d9464a13de01bcc43492a8cb4f2b419c6b86e67f2b00eca75a3a493f5960a32382cff41e6155a108484823899cdd0b1dcda6054597271f2c0c6ac79391970c60f5a986d05c081b3c585df18436e1b634a84d5fe971b8cffe635a92d3bda683c1de9d56107ecb657413745611dc746d7a67c23c61f08b495ee9709ab15df2a}
\pessHexLine{c2831d8f344dbaa9ef0baf3560f7e0922c37bafd40724a9a8eb48ab9ae132af79216f750765cceabd71de65d9634493f2781a3e3c97282eb9f7f85861d8253d29ea51d41c44ca3714a6ba380fa5b72698113e291e9e2d6673b4b952314c5c070f4e1868c4b9223c1e18ee50f43926f77a1f887a16f9f71efbfff0c6f27e095fb2be1f608290ded9fa86f96b65f9433c1fc947381a58a073c4d326c013ba088ea}
\pessHexLine{810641a0d659e67fa2a99f6c91adde6a328d8bae679f31531551b4bde8c6e1d354e20e84eb1e112ee267db608423eef70acba485962b700dc6bb46aa89b7fd83124411702aa531be67c3461b6f859cec1c0f4ddd826f101c0a0d7599114e72b32076a7167531ff4ec239d93ed4489b6f6ba5ef68ffa8a21894aed8a3dd06dd43ba5c5a55f20ef79b84c8d375978fd167854e7bbe6bca3578fdd89d73b5533cd9}
\pessHexLine{bca2eec0bc68613bf76af85d2fe3fe3fb8d7803f7de46b687edd80810db5b0f1a8de807e8d7482211d2507eb8ff81d92b0e11b599b858d71dcdd4898135897e38e616ae366557f1b048d65a6a875a4f4f551a0e3f6bb65fb9b2256b273c1ae4bb982a8f9163c58d513a54d3b3fb6dfc8ea2e7bfde147b26faf19c89dab598956d211986fa565ebc27e0424f404b42cb8a174bf9533d995db2dbd81e375bf469b}
\pessHexLine{152e445a48cf99f8e8dd197dfda5460df40d49f11473c86373bcda327ce131edb6c13cea5ab0bc071943d789d2bb9de4fb3d2e325ddb6b45a9245b326ade2fad9c802d97e93a346242fbf80aafdba6eb3ac7462242e3a70ec3e89d6b63ea7401b9c1f4e97e8fab51216dc59573aa7dbb7709c3ff05d1ee2cbb1546273d206deee6c3023efce952ad611c5b78a2c3e7f5d7e83ec577ea526fe1f552a841abbbf5}
\pessHexLine{378ab7d11a1c1c7cdd22dc28c3dd1841edf36eaa76a9c75b56e4961875aa72eb289657f0d2c1cdabad3dd1a9fd2eef69d963ef457bf5da7de239e68647e2f03019b767e720bedee82d0d8bb64cab6c1db4cbe3796c7fdde03f80fe03504b0304140000000800000021002c59c125590b00008d3000003d000000757073747265616d2f5175616e74756d416c672f436f6d706f6e656e74732f456e636f646564}
\pessHexLine{2f42697447617465732f576f72642f586f722e6c65616edd5acd6e1bc911becf53549083398938f6fab007055a44f6da810059f65a0af66070e9d6b0c9696a669a3b3f14b98e819c02ef352fe01c374f907b1ec54f92aafe9b9ee150a27e564056066471babbaafaabaaafab7af878183c978b7521664905833884a74f9e7e0ddfd5137eccd92282c33405355842c14b5e2cf9240adef294b3924fa0ce27bc80}
\pessHexLine{c3058b130e4fa327908a98e7250756c284977121ce7196c8a1c2f1a948391c1f3d7f7172fa220a0eeb2a9145b9ef74c1196759307c1c04999cd4290f02912d6451e1049657757698cea2a35c54f63143cbbca1e7121fe73cafcae8451ecb09daf95c1471bdcb82efea7351bd2944262ab1e476fe2b5625a9388f8ee54cc4d18b1f6bb18c5e8a3c7a2b2b566dcc3a637185d34e64919dd4d9ee463e13d55f505c}
\pessHexLine{193d63a5886fb18e7e9f2ef86d969e5eb245103c1efe2ef83d98c1e1a52c26b09245109c25a284a98c6bf2b4f609080a83215f91267c7abe86f757eab2aade47cab3254790641e0439cb788961c33d53f1a9c455d9a2aed839eaea99dc480d82252b849af7e15b5631d887b3f5827f840f9ce6887c864f9e899c15eb6376ced317f6294dfed82c1e2c9235e2ce52a048c43038666b595760a54497625225210c}
\pessHexLine{64c1e2949738edb5faeb151a928684de100e31b657841dcd45bb33dc9288414159f005254e6ee0e27a07809a20a55429412e318710b6a04c58a186c86a48c9ecc60e00e58f82c7281517e5e95a65150a1aa67c8953591cf3b2c49cfa93d21ce016ab24e3648935a904d40065bd58a442db4322bc89dacd253e6615e66d59d1328a769aa7ed8d003d5956451d57350afb9e3639d80174c450e3b30f27ac0ae132}
\pessHexLine{e1050f0008c0530b998505e34e61a2315cc852502828d5a026ed03a62268815ffef14f2f321c647ee090957ec878967cd43e3ca30dca4b7405cf270b29f20ae414580e6c324709f871c1444198880942a60c53f64cf8d4cd39e6d3ea083971d5d9eb401883cde3217c1586ad3dec1fe0c6be7cfe45444b96ee916764c667eccbe77f37e6a1dbee66de5b22f27bb00ffe085ff5d878684db126ea709b88b21279}
\pessHexLine{5c2973529e656c13af71cec79b56a24ad8cd523573d30b7a8e802f3fffab0f043bbc7f809b411168722121c1bf12b6e4902c692496f9ac382c66a4556d9ec62725b22dbcdbd0b8d7a36604984bc9125729b83456cf4f5e9fc18ca851e71a322e703c46a19475119bb8a740479ba4ca52cc7b2412e4579551152b66bc0aec34e76a9473842b14e9c2c008d393113895ac2e5735b5699013f4d25c85d53e7cf9f4}
\pessHexLine{77107b7675a4ac089108d19704e4408bf39f5b0f1ca3ab61604f24a729d4e143a3919cbecc615ae708fbc13760a746712eab8ec68e22df46e1883715152fd029f6d82277550cd340b187429992a685d39fdf91f746a063d1476c8cdc33c3907870e0062dbfb5b53b0d6164cc3b7049a9e35607a32f62743d3e7c85150b1e22b7c289dcf5aa4e2b8107492caaf5b8c49a476de4c191db11ba0c4b1d303fada8f3}
\pessHexLine{b71146b88f1de0ddd3b18c93c714cf3ba09d4b3893d3a94c85ca7a8f0b5bb8567ace6f00da9e9d58749f3864191622eb064bfee3f8275e48c7c4b1ac710b89fa0f1f1631a37a494dcf783646bd117a468fe3fea914f8fc0bc1bb0789feaf98a6743ce1dacb4e822852a6493d82c9a74a328d3bc16384c897384db5dbb170e743357351c859c13255bce0e44b819d1045c1b49099ca335bfda9f850ccce3002b1}
\pessHexLine{10eaf2f71b23e9c17dfe57ecb0b07c33ad13b67f33a9aa43022dcaa8e6055b09dbca195d6d8a784df32e040c1cea507065b65dbd5b6c69845d79c8544740958f297d2dc44305a651d805f3b4e28b8747527525549aeaf6a4854c8916e9b3f206281caab019aa80922956c5a621472ac70e624dbb9feb96c90de99683ca0a2d73887606d3542c36f987401a3b91e34698dacc87378d70db693d1ca25a88310945}
\pessHexLine{38681babac22bb03ab08b024b30b071dd90404ac4264243b6365c4ac8c12eb4b27c18fa82ddeea48ec70dd46087898cbe9580b7b8986bdb18f1d1b2a8ab194a5ce24d504de95d6daaca6aa026860a480710dc8b684c3ae94a5e227d425aa520527465ed94edacd881bbb550f1c4940fdea521432cfb81264382942ab78815baf980aa95e4a8cde5aab5d9f696476a87b83f1b6653778c674645d15676187532c}
\pessHexLine{9ae4ee60739307be9af06e7cfc2d428951a23532c3381259b97bf0f9475cebf0db8c86ef4595f3f2ff3d166e1f05c69a3bc5c26662dd2804b608d73e7fd99bd5cae3aeda5537592c4712d1151fd6c3a5baa710d8b4c6e6eac83b988ff4e39b9ecf461aced167a8bba5507716ea70187ee31dbbd46daeb0db54abad29c452a9859866ac75474a2d816fd09666741dc2aa21462cf3630c150eef5d8ffbbe39ad15}
\pessHexLine{dd2a28d8ace068b8a25eaa6004dd0f20aa644ce02ee9b61cce581d8bdb01763f05cd2e67df8141b4c7c1ed2583ee65807fd9846e10a13b38719caff0246d57f124730fda4dd9a6d6bda0d594b84317b1540130c2f114cd2117bd9eea5b21df92617345d1408b86d90b8c60a39dbcd12506409cb07cc6dde5890e4b1b902a70100cd53192ed2aec7cec3cbb4307fea62015d9037f93e85b27d0356fd73bc5f8a0}
\pessHexLine{4ce425f45ae18cb85e16f58dada5cadbfa87ca1b06efbcd111d46573d8b6358ce9adc123bdd9be48f251228fcf784e6d3a52a4b789adab0f2c67a84a6c526be2b324e4645164ac546ae3bcbf412e521b1fba57a487c8135823d19b34747fd28ceb1b06918caeabf459be06796e6a7ba4f909bdabb84c6449f55ca1decfd8eb56d57506ba35302599c93d7bbfd3a2182f69c638696cb53455e938e7bbdf435cc9}
\pessHexLine{d25a8cdbc77edfedbda5ae9c37a425f08f4f0e79cccd1eb6522c6645fbed43b7a67773141d5d4b5856ab97672d094da15fe7ca699b127fbdf8f158a46b9897300802ad6c1d7d6ee436476057c68e0b576183e1268e76cb973a21f4a7fffec7742656858e512f34afd6d9a34dc7968001b6c8947f61c384a84db75c7348e66ea9698d70d1dc2d8277c97cb4a53fafe46c466515f3f2ceddba5e263c57dd92d074}
\pessHexLine{5c82794d880fd4cb3693b27a988a87eb53d6bc13b8cf1c4d7239a917386ecba613faecbd866995195adb99d16980a3dc9def21669498a29bb5f39d5a7f23f9546f6adfcadc2a68b3b8d942021d95b7a682418fa015fcf04373b48a6987be2a8a808ea57a194f91cea70c7f87a1f76eea56ccd1babbf6b6346af864bec927faf5173d3e31fe57c4613e1c800e8ba862226dad989fc8ea15cf703ebafbd3cf5a70}
\pessHexLine{333f57a366c5569aa42b8c3ff413db26ca37a3b7f9567a9b879d68da95de361776e9eddad868c7c71cf635dc3b46881173be1eebeb9e642e14fe58b6347456d6e728b0e132edaee6b2ac6dcbd5285f8df47da17d970365d74dec2cde6561a73eedc9ab8d32156e5e61797a5ac4a3a262ebc1e690bf80e4a2c9e5e6a7cdcf177d80b736d9fc9817e317a2775407d745ef9839342d312417e1edab06b7906a0317}
\pessHexLine{bc7bed9a402f1ab53a093aa5b5015e3da15380288cbc8bece7f19db3a99d17d7a47ddb3e923cea245cd53e1aef18a97d36ec9007aa54f566ed56526d28bb620fdd5280ca28e1379a1a0d13dcfb5b41fe15d0e863d3fb47a313c8edf265ee2361428586f72c22dda8998b475481a9d2664ec17ac2a3729d6534e2a636fc2f327502ebd38462dacda183c0a48378b4a7678eae19f5eeb8b2454a775cdb7bd36b5a}
\pessHexLine{d3a0d59a9ab75657f5a4f7d58cdee34ba89b37adf7dea35efbf2e9eaf6b47387d6b9561cd97740c12d4fae1b5ff35961fe5dac80318daa06ad73d1da1b84b6d5f25e75aa6ecb7cc1b1f5d5a9c0587875c4ddb497bac710fbedb756bb46f0b6cab997c6c31b44b8e655dbdbee7055693b9fe6a2562d56af54f1d751ae5e43a35015be63fca7562af769653e297714cebb0ae7614b95f7eeb650dfc1f4ded79a42}
\pessHexLine{94c4fba5e79537046de8fbef6bfb6c328089762119b48a4b134798b23c9f98afddd25ffe37b7f1b37ee87ff79b1efe0f504b030414000000080000002100ef1c6d25db20000050a5000042000000757073747265616d2f5175616e74756d416c672f436f6d706f6e656e74732f456e636f6465642f42697447617465732f576f72642f5a65726f546573742e6c65616eed3d5d8f1bd775eff32b6e50c026632e}
\pessHexLine{2d09691f36de262b454e0d28b2632bb0106143cd9243f272c999cdcc50cb8d13a04f81d3a7a2e8bb8ba240d35fd0f7fe14fd929e8ffb3d778643eeaed30075226977e67e9eef73ee39773e3e499e15d7b7a55c2c6b31980ec593474ffe4efc723bcb5e64e9f5589cafd7825e56a2ccaaac7c97cdc6c997d93a4bab6c26b6f92c2bc5f9753a5d66e2c9f89158cb69965799482b31cbaa69292fa195cc450defe7}
\pessHexLine{729d89179f3d7bfef2abe7e3e47c5b2f8bb23a3573895759ba494e3e4e924d31dbaeb324919beba2ac450a4bf8e536cdebede67cbd18ffaa96ebf1cbb41e7f2a77d9ec6b39ab972d2d9f15f038cff2ba1a3fcfa7c50c96fe54d63f4febac1a3f4d2b393da21ffefdd575764cd7af8b72367e5d94fdbb3e93e5742beb24f9f8e407c9df886700f55c64fcf2e4068613bfcbca42c0e0d0e6d5525682412716f25d}
\pessHexLine{5611d0af97b7b0d1742da630fcb6ce4ea680ed936dae7e15d515e0b22e72312f4a1a48e60b91263478311737085ef1b64ee55a7c249ebc1d0bf1592db6158c5ee4eb5bf17a249ebdfcfcd548a4f94cbc2ae6f3622d052c13a687a6af96198e74550181640296978ae93205728091b35d3aad61041efb4c0cf41c4371021389296df65202388828aa6c5acb224f923cdd643ca0051e3c2dd496d24bd87fa4b182}
\pessHexLine{2960c37988284992776929a9db373f4beb549c8a57b7d7d91fc437046984c7a9782af3b4bc7d915e66ebe7fa29368656b4ee530114f90744d48978811c5011446e64898bb94ecb14d723f22c833588cb5b84046e70c4103e49eb1364a9faa4be2908a909e282414868815e84932570568814186489bc85f89e16f90ab04bb331ac115989076d0d5c440d43580084abbadc4eeb2d2cf8d730ff2b98f3457a5b6c}
\pessHexLine{6b8519dae11066caca2c110237fa6596ce4e880caa625b023871853496d04f4e09c4c240d262598d01fc70029300e270252063a6997c872d713344ddd76536030aae3335b26a7dea60d48caf066546714071c2a030b4a8862200844bc4159a0d4cd43f396c051e0af1fedb7f1452ac46f0d7fb3ffd9b5889f77ffc1731e05663dc811c8e09ebf8d67dbee2e77664de078dcca38e5ac7e1a6417f5cbcd31bd7d4}
\pessHexLine{ba0e6c1bac82ba9b313af666faf61a31dc15ae2a6cdbd893c3913eed39bc395833359e36c8d3b2e999c1e290d03874ba1b41881a0716a37aeb0e6362aaa11814650adc5141b3cfe9a75f008db90381547827cb22df80a48646aaf9f8b3bcce4a20d59a185d4902645ec5081234e50e49b2da6e8097d375912f2a3963a6857eef64b1ad3cee0575bb5d839680ffa3743b91b9ac250a7222e5aa4e174cc6b36cce}
\pessHexLine{cfbea2993ea389062b58dba7a878110cea6747c49e9e01c2de7ff7e7d5f85d8a8f1e8f5028159b6c91beffeebfeceaaf912109b82e3711dff08e7079a27579a401aecb02e47d5a2eb604b32c07553355ea0910b23ea9242822d86e5d4adefa252066564093bc80e1e77390e6d49aa6a44dfff44d0e9a0646dbe620df66e76af0ea82c0a1e1098c7d1585c760b284df79f3488c8f86ceeb0038270c1ce2902528}
\pessHexLine{36b15c21a5adc6b27a51d3d326d8e6a02ed6c2011388cdbc453e4bdc669e6daeeb5b83cf35a80267f1ae001ee0cae941fbc2e997e6bad5308fc427ba390e39be2eaa493107969d90bc5d76eec9236744ab5260561b359481de90479fee965aa9533d0989739d6d362929075cf45edaa7fd0c1e35a61912041bdd09bb0437a02f050f861f5203bc03142e4aa0381c8e28045bcc2ab0eac49b70b40b6410ec9828}
\pessHexLine{90ead5374814b75265eb7983549b944a1b6ad2f84a2c95dc0e3690fd76ff16a88dda4463e8c82e902a3e956555e35830cb9a0c48a0e388da5576e1a9f202b093a211540a699d90b420848eb04dae85a2123dda4ef1c5dd339ef7bc29eb22860193949c0b0bcd3360049a8c15cbd8d19d8fa06db6063746bd320a6c1085fa90c1f155065b9ff58747743b4f0fd84e73e18326350f35c57940338cd33a2d738d0f}
\pessHexLine{69a5825d353ef047095a6842dc82cc5fcf02bc793dd1aeb95e4b14a8fff3dfec1cf8fb732cb147f17d0afa6fd02a17a889197ce08fae2da1ae9163c89f0c87e3ea76b369853211efb1c00de9af0f5cf74352eff59158451a7986617ccf62483de34031820c811303cbd303c0f2f440b0845cd18957d844146bd6863d126f6a098e897b478cd9153d6ac3986d328903fd905d3dedbdab06c09d69a2c20825e5e7}
\pessHexLine{f016c4e34d5acebac4a3f85a829f6b5545853ae12407fd83ee30f8d789f563c16981f735589919a894e974bbd9ae31ead230bac06651da652e77e09b8302a80a314f4b238e61600cd89cd74d51aca33f8120d68fc7b58a80b491482b9419054dba0e466a8aed6084b8f8699bbfd940e1a79c81973f3338d2819d86f11ac20cdda61712f4fba0012965d5e1db7131ff3417f36d2e5cf88ab3bf7740af57c40b02}
\pessHexLine{f291e83228e4b9eb20dba1c218a3cca76596568815a699138461817b71d7f91576d003eae53a48debf4ab5a84f8191014855b649f35a4e81ea5c028bd0b70e7ebdcb4aa2565a7a227929b12566bbafeaec1a66a7b8147ae31ca0c2250ec2ad0cb44d4ffb188e51ceac992a7013b7b00d58fba00962506038cbad42fe17cc193d77d3583677a7750f6a6be1c776b0770b757a050ef2f15b79c5b40264010ee65b}
\pessHexLine{83d4b70225885823e6d345996518520349635cccccdb6882d3d33e59ac6a5a9fe05c38e824fbed441a6c0d766abb5ab21ae9a0db9b95576ae143b10373b48978b5ad9dd11ee58d78a3fb8e9a03e34208561756d334470da08e121c642682e4f339cb6987dc116531a9a71823ceb30269235f64b47d023bad4a638fa00f3df15f8d30d8e4c0729db398a13853a6467320260377e59602c44e7513eec051761e2a}
\pessHexLine{c856cbe246441761d6b077a8f126bdf67a2a0f1cff43ef2a156f9cb717625b71d8b2b9d609c6b33fe4ad36e7f14084e85e647956a66bf9bbccd9425be733210df2e1a72d33b47a66874254ef8837a0ddef454efdd562cbf99a1e62480ba6c0f08d904bfb9e5d49b9bcb02abf21b6c5ae282b56dc3785769c5096d7053d9d65955ce4a90a7e5b1fd0e3c3f37a023a3f6a503658316639a2c1306897250e010eda}
\pessHexLine{baefc46f7e63a9add53ee4a61f7cd06e6b518be130b416ede23c96472f95ec40eb216a0b04199dc0c21651a7dddaba9ca841b2637c9e47b0c9e73e224ba7aed5069b6069306bc59d6a1c624f464236ad28f543df0720b5b5ffee1ed150cc1526c0e4ba3f64b403a0cdbd950402f057fbe011ec945b5180562c0dfbf540267b2373e5685c05c12c3a1858913f71d58741af8ec165d8fbaf0c93cef2bd67068b08}
\pessHexLine{5680a465c6fc56d0bec05a8bd8c6d7eae45ea354b11b18cb331cda229294eb24ce9bb2cd62566bbf1bb35ae9a9cde188a2efb0f70ee5e807527a8ed9d36fbbd40a873970bfde00a29b3d2c64f640476ff286f536ffc60c11a5093d134815234d880c2dc1a55672d01188717bd40902e6045c56782c342f8b8d72353c6b3b46935ac4805792aed72469f69167540ea9034a1047df7e6b08012dde8305d443d06f}
\pessHexLine{bb14fb7ea9b76dab7f39da6d40264ab9264cd6aa9f0c015f3145acc4e0f2962cd7a1f51f60183e47c9b35d8d62776741c0e363577aa97b8b37d4ec02dcd09fbec10717c2684ad7f59aacb37c018ea722ad7deeb06a7d664eef881878c2a0ef4592c46704083c8737133c01f946eabc159a7e89bf4af149df851896d8d7fe8dbcf8700942864f5de4de95a32479ce9a4a890a3764779901db833bbf7a4bc930a9}
\pessHexLine{a836200430a4624e87e35bdfc0b631a2807b9fac6bf18d6f9d68284033787a4532a15f8482ce933434ae689b9fa84326d77127b70c1721e7738d073e598387d8669a62de102d80e211efbffbb31c8925feb99278f2690f72afb217204d4f138785faaed39291bf446791dc8280356aa1596632a67f3c44dec81ca30feb6c8e472b19321880980fc98766e172a5482c9c5ab9c67a67ca2f860eb6ebe7a55c1c46}
\pessHexLine{a0c1d6f66f640dfe52998270c4859a037eecfbfe8fffcc6eb5e61f5ce8877a55d09c117965d77b451b54e4e052bd1d109abbb377b1aabf4135af7f1a1be1986a3ba750debc06f6b00cb346fbb51fbfcccae27a526da753629ac5fd300d0e0abe814e3d196ad65929d6b97a40d6d1646466873fc791148f870f884a4d72c88bcc1bfefd9ffec3cbb62060060cd28b4443ee4428b67227c1c62672b860d46485fd}
\pessHexLine{f751ad0fa587a4609f046d10d9f3414c3c39e66d30251e101e8844ac9541501f1f200846341e65876bc5e327070872808031b931c66d6c6ccc39600980dc0ec6351f90c9cd269b4998787dabd567bd04ccdb24b24ef093c5a4fa1d1d616b873613599701bcba1f7837dd86c341af743d1f7f0f4c70972dc42b9640cb2b7d3aae986a5d1b9eb2aacf1891fbec94907358e4d9e15b737acc3288c79841763a1cab}
\pessHexLine{4903d3a67592cdc8b5b3b29c42fd4026484b2a5fbc7208e7c32aa96f8a139defe2061e2882fb16877cb3ba78db93c2a6dbb2444fb095c494aee185b3f7064b6e7797cec43c5d57d91d48d351527e20b82bc4db87d43ff8c0ba595dc1e01e63d968b15640b551400f672a19c5c593e25a4ff74ef6865605ce00aef1cc49540326b8be06e184a4abfdabc355caca591031abb18f7bb1b68b6ccb9d078805f1d147}
\pessHexLine{02e83da22749f1124fe371644ae2e8c3bd43ab51715fd60440505f986d122f3c65d17cba477cf612c1cc322de4d0ae175cd2500cba328b5c1753165191131be7cc50f459a1b264dc8db3114393f8537eb80f2449af28442f1e3ceb79fe73a070b84ff1a02047a0617cb1d57ce7f57ef26313416a0ef8f44e03eaa05597c2a75db1af6a8f8827205040835d24c6b76cf675db1b8f9329c7c9df777d286b5b99f4}
\pessHexLine{f44d3193f3db4e65678ede2dd760b473a214ed9d4daa66c2c07e5baabfd26bb1b99af9041e5272f05000318f43f9c76899842e60af00d885ebc684587e30b3afe9ad1e66fc2d5c757cd5c7f86b38ddf76a010e0607ab433703c7e4e05cc5e3bc576e4c3be9e40473b474c773de43f8e0002fce0c77a813b74fad93efd66a0fbb09b5416691272894351c5607ec171f2d49ecc139c65dfcb5c36688a14da30433}
\pessHexLine{934c75143c8c0e6cb4be6d691a9a004633dc19543b8c9a835f7811149e63be5d6b5ba68f70575b322bdb6985a59fb0f582a31a32a3df3ab2ca71221ebe8b3e22947057456f10de6ba02ebcee4f83eeb03b99e5469d52e522f10f80fa739939149a5836f5b366ef05fe4fef0bfe4fef09fe4f137177a073622c90afcae52e33f6eaa799a987d1c1aa1120070f8af11e81b456b5415862a6724d555510fc5d67fd}
\pessHexLine{8c2a67b2bf580ca153071dcf3707c70b22830cc334d21ef2eb22d9ef01eab88d619c9d720175e75ed26b94a823e8fd8ce61e6e2a4dacaa0e00233f93d5aa90cd3052908bebb6f40a1ba247d70672ce11f9516520efbffdcf7d3cdcafbb68af8289f735dae5fd777f6e2b77d18b18b5968e9816b48c78fdc9ca29d234b9d21104d9a273cc651d715a301e2005d9d19891a176dd037d348a5f00498f96f8b73e74}
\pessHexLine{a64b0b4c2635ab60f55e1d25991327cca31d43177a6f0e970044e098f2c152986410d9aaad6660b0a8ac3c5daa569812fc88991aab5cb5986e376f078f5bfb69f070d0ada5ccee88fad1bc2837937cbb31e5a2aa4c14a5ba428f2dee39c7a45f2ad1a08b2d640553e4b335688319ac116fabf831271fdec88acae4132c22b6671d78ba516c2e658ed9c13a7ddf2b52764b46e9c5cf8936daaa785475a8ba8f84}
\pessHexLine{8b437da161ca7b2225a3c3d853f0a03dead4d88ae05f57020c5a2bbf86515c3b2dc88dc6bad5ee555b33dd2f33a78d2f87c30e920acbb8954313dd634b1d5e7488b6a5b011dc94776e95d9019b08bb35b7c214fbf532a3ac574b51e6f6085d0a35071ac53b7030ffc4582886d094e4f44c40f1b428d67b282d4a584ede788cc24c0694c17c5f449b810fc6b89a53a7e869dea28a1852d5f388f56b5950d1ba4a}
\pessHexLine{f232f6910ca067ca5fdc326da5d2e66b895da94adb7af097b7139509e082578713d9df33cb1879b305e53423e124fe8e842e63784dca449d8281147c97956cbae23d16747d82923de6d61a18077403bdafcb6d96b8c764fed536483ddcfbf531b574cd280a0668cca676f1108857caf6da547d61891ade35b503876c2a75bdfe09276d62e154b86215eb603f28968ce96aa1783d186e62876b8ea6504a0a3745}
\pessHexLine{a338440b54f1e3a9d7d7d12a2dbbca1e755a1e3a9c5a2d5de3d2dcbb8ea1f6c18d1c06a55dee745de55da3c8cc17ad755ccea49dd55c526782eea599efabbe4b36eabb648ffaae36601f5de5d536e0c3d47ab5d24aff8aafd621eebbee4b76d67d79cce890eadeba02575628873d2f665bac84d5b2e125fe0e760352644b2ad092a7f84add44a6d687fe0699952355da82ee128e62bd8ca826a4c6914b089c26}
\pessHexLine{f0871bf4cf45a22ee4b8b7cb120da158255a6c28ac4613b36c8ab74b117c9cec7627087024fe19bf71f9a3a86299a5b32661b003818f5f2a5c52eeb8fae54c308ac7eafa35db03477b59d4bfa00c431afafdb77fe2e16daf9c1aa87e2ab815812828ed1ff62ed5d000dd97f0be5f333532de9b8d7163aa7d23eb7d1fb2bde143c413c44e19d8c62cb67612bfe6566738accd7aafb697152fcc1ec65282bd8bc5}
\pessHexLine{d6c5a9ad5c787d9dba2a9401d886ee0ab9f0e4a678e320ddc9e6ef37bb07493bb093a7e223b48b29f70defe169df683be7eca11b24c57c826244f929d115f4d943280209c904da002d3aa7c485140cf00f4c1b444920f19854cec4cb8c2b08971e695892e25c604d7fc4a860816bccaa7147d4ce4ff6b725a3128b80d1b606a3545f5d59605cf7f296139bd91c7dddc860f42cbffb3c63ec6d1c5a9af8419f33}
\pessHexLine{c7d0ec6b33576dca8fd284715325a60e513c11111a51ab8890035734000d4ab12ef8ebb37c85f7a7c26424e126f03f94e378d1955e04e35872be77ff25c42777c26ca5cadc36c135f0b9a77d4b077b9be39d4bdcf9c93c1d38f424af96bb07c36438b4f900ddb69273c67c20ea35d548db19bbb00184e54bd0aeedb62d6e2475c129769ee07dbddd9011e8ec0e3d8987a4ce5042dac6f74a06e8217b318c9366}
\pessHexLine{d4d11a050e5aaac1359c5a6278a5ea8d9b2ddbea9c1bc2e56e770e1c21527a6746bb0399406fd3a134859ab6acf95350405fe8c7f1107abf10b9c7c5044bb2bd6f471db73074baf7679de0b4e1fedb5819774fdd2a3b6e626aafa887299d6b32f17ec3b7d3629bd7e62ecceba292485f155dfa8d85d7c41f4110850fd75e2163385434a0a1ec4d3a5f603e12df9049f7f5863c3f1252251b7147bac4b78355ce}
\pessHexLine{6829415a3867839ba43654c8c4b05a1953316f6373f5b22cb68b65f2768529176f455a52608cbb72065da7f6ee38935412030b80fe8f1deef2eedefff15f3d19eee0d284314d46d59330677b8367e5bce0cd88cb929d2d8ecc8d951bc74b1ddccf727b2ed815e5cc66ec6d612fe002aa6c82a7f96262fcca09b8961bf19389db073dc29558ae36b154f38ef3fce8d9b2207793ae2d2fcac4abd55de2009e1b69}
\pessHexLine{6e97396d4bae3de8405ec3d13990bd5b66861ad0490d1ce081c118fa18e2877ff58fce6334d086247f9d4d3318a4ae4d73ed733a463b5552c2a9f1b28e962a95533144f06fbb6ec935998c8d0c7e6518b5dc8ceb3451694fb8304b95e47dcac02ba9fc604efbb945e4ee415fe035d6af2620f3e074bf5bd73a43d0756faa5bcb724c08d1a32893a6acc979fc24f0273bf373e86096af9d6b40df7fac1f523f4b}
\pessHexLine{19968ae8b0c3b94bd7f4b4f4a39a4873dd6e738f3ab7ce47824b79b15e6da466964d533b2f42620ac9a9f3e0ad15415d14d37596771c394409e27cc49868d2c563aff37194d1421b71ea20ccf7cad70c90e3e76e52f59297bdf909a88d2638fa666f76539adba995eb8d82d5adef82c60e24da3d74a3d35fbabaaf315c7c87560f72639f0c5dadc397982c7d14b8d831e805eb9ed58e0bc4262faf8b1b23043e}
\pessHexLine{09f3729f3c0066157106f091bc94c04ce0ecb2c4152b87aadd523ba5812d72b0bc3c4c18f99248651b3fb217981cafd9ee24a5f60a9aa878f1e5483f49e7cba4bf62d9733f0c1caeb1610086ccc14c316868991e9b236521c5fb7ffaf7a0af5366f2fd4ad9e3c55719222239565647c46083b7efc56e4d9a8c1fbdde7c1027db2e4bbc81c276d971279bf818e1728868890b964e8b5acb13d5955c7296d67c2d}
\pessHexLine{14d24bf83514ef3a6495b5140d9564cd138e045b211915ef2426dfd0c5d6fe67aac425e0428564dc2bd19cb4a58986881f21b9af90482c1febb0f882feb4d5de085424894b7d2446277225ceb1a4392646aaf0f3b866b2cecc5d4480b58ba40ff5ec2f27e90a3718dfc21c9e910a3adc8557c3c08e141064789b190d3e7e1c7ffc2458977789dfc1960d867197e211883cf19803b9ea14360e70fe8824616d1f}
\pessHexLine{bcee175a46cb901e3d8b50683c90181ea8c4d22439c6a8c34e3cad8701a5685bc32c40b9b124caf09c5d2687f96ab886d05b7748c0f5c37d0bbc7d97ad36b93e78b461233c0fd65f676a353ed4178342bfdd8ff374fbf34a6505008c1a91fe644ec7a851a6488642d7efb21e5fc57270d634e942ab2ae66a3c9c93a1863c8ee87b937d9984a6e5c4b12d15045c71d55f5febcef16ce36856e721f5249153b507}
\pessHexLine{ab2971e73aa2ae24726816d79c7d2a7dda72df259b315fa2515249fca8a1fa74aa4e4a56dfdd428b444100bf1a6bbf57c57701f54b528e01ffa38fc21a1f95778f50700fa0625fb05527b89c808f9ac39862a88dcc974eb1dc50e55dbb79d9e6ab7411534a4dd0df925a8d3a4e64fb58529123600fb8ee11f05186957f9b0b15e339e3c7728cf94605aeefeafed245700bcd399eefbdf6f22cdbe1e38a9f43ce}
\pessHexLine{c11bd7d33037ae8c89173da36fb99dc617a60d634e5d24a44cd3c17eabdb93ac876ccb05205b186a09d11db956001dddda9488ce1892210b95d889f99a0cceb3f0ba157c451b77dea8fcadc8ec818e53eae87b845799848698aad5d7c4d2079e7f3930526f536aeef0e7415a2e22381e4ccbf942c4e834751b4b44ed395a8e7ffcbd69613c987dfa5dedc95b5378c773cf8e7c59f9b4de82e278fdb1fdbc55f4}
\pessHexLine{13e9d4af9a2e33fcb43a7f00dd5e708e75898a5af083df98ed5894eab363941e442ebdfe42f7ae28b56255a3ab4fb81361e5759150c9190cb0d41f48d64a77d14bdbc688006f250b6baf2ef06954d78c4b320b348c687927f8057203028c70cc346ce9daf634bf0534003752a1e7258166467ba23a2959257e7b4abb2ae67c1bbcf2be79bbfc2179021c9a3295a3aa09007e85b7992afa914cbf0cc0f9ca76b7}
\pessHexLine{41a5077533f997e6a3e3b1a2ecb64eeaf3e21d9ab0a57f3b932f02ee8ef3b5818bc7d26e24f2b55ad7dd2de5f85c5101d2cf503ec6540e027ec25e688be4747a0f45e6c76e335a637e4c957950b1b0fff6018fa4fc9b03f65e3dd0de571c40c76e8210ece6279391c03fcc172bbd2d10e12db7c11028d58d307eac4ba1f951e3050d3d49a2ad5b3eedaad38358d89fde936a3d885e9a7679974a35c44ef575d9}
\pessHexLine{5a6e8c90e3f2544cfc47baa79fedc545e4269dee596eb34ad759bcc2936992f8183210c7b0a146d1c8c0ff31fcc872d341bdedc0a8b3cd2741f35822ea0d57d83501e63c50fa6c9f55a2bf70f87bac2f610d68a218516ce86b6a1c763683f0900e4a71581f6c963c3d3bc3ed94388114b3043cac58677591ab557883ea4c97857da0af94c27649fbb446eb5f97f21d613f28eddefd62bbae259703df8615b3fe}
\pessHexLine{cb080db9793c112a221ab249db6d6b98629957c7321aef1f6c25aa38bc6b31b126d1f53c3e603d542dc3c19d2c9dab0c5ffd55540e9cc859bd3c798b91b38f9ebc65eb12cdb78625e57f7b64e1d980e613113f123fd471debf0dbedba118cf975b7e05b3517ec1970a6803afa16b5182a186d0f0b6604d4ef39dcec6ea3d8a9b54db8df91889bf132cd18d93e9708cbdcec413bbc51f1dbfc591bd006664e33d}
\pessHexLine{4dce518209a6269d1f40e6950703c21b05b6406fe16da3e2d9cbcf5fa9da85064442e2ef0b94b09f86cba3070146385b031e0e8558bfec783a8970615fc044ba4668e6f1838029327737e5fc4cdd9943134bbc45c7c64d6539ddaa8f03c480675d5be56a5e97c5a24cb1c0eb57b9acd3f2f6991ae17cbd0007b65e6e708de30d385ce0ee95290c5899e9006cbfdca6798d30f6be8dad4625ffd5ac4df7f6f1d0}
\pessHexLine{e7fbca66888e8d54ad5f4f8e049b222b78159f4703b4cca8fa9ea3d0ac550bf5e56c1cec843e308c13385469fa3001fa001e7fa9df9abb19061a19fa22c900724368fa4e9645bea1abf32b7b1a3f0c76aa676e41803b0c50b4f3ebb0019b48a44ad90f3afc42353b7d6ed8e80a411857c3bbf3c5564345de0e0e9dc2b913b1ad488aca866010e43b37fe10b749990ef645f1dc90d42034558d23e87dc67a73bd}
\pessHexLine{ce9c40144661f45907b0f3ae28d5571778b6b73f76bfdf99641c1ea1ebb6d4771f710015ae9ae9bada9608580572ea464e976e2d9cbae9876703a76d463540e9ba89f5cafb94f59ecb7e0e391231d726b510834ee50a2e09d22572b8ac852a904313bbed2ce4a2c77bc7373f90029d52d3f805497b8e4a5a808386e52471d26382fb992e9ab7adeee367f714c55c00d7047b6b3cdf8cb977f1ae9f72fc304eb2}
\pessHexLine{16ded9cb6acfb04ff85154e3016bf6803f1556f4225f0077252a0488818d900fd477619ddbc5fa45260f8b2a3639cbbce71b44c24c2cef755072dec6be015df4aaa3f48f11ccd6f5f6768ac49ae5b8e6e63fd28bb3130a99c99c46e9a7e50324dc57b57f0394dd95c98968a1032dd4f6169a36cfe8fdcf34f30d09d14ae588183f106a772b636e8555ac48b92fa4ba3e8dec5e35ea43e94bcdbaae97809a11a4}
\pessHexLine{f435eaddb1609bce5cce262be7923f07bc89cee6ccdea5eb2d7d81ded6afea5bd1d678ea715de005c65e6e42543ca8cb6543b0fa9c1f056850fbed34f5ae20b8a3361d1e281f382691e5e9269b483af9556aa4ed8e17ba44cf9eb1c676a3c31c4ef29a3ac2bdaf5d3a19046a484ac4c28bd5f031657c15b5bd9fc07e3685def7dd80feb4ba496501482d605d404065b6216f9edf59a2dacfaab6589ffa2ab6bd}
\pessHexLine{affc943ded9b6cee6762d83c0c433e6ef645907b41f079a66f6fe5a79a473f9e83bba3eefd266f04fdd6297de255ddbb083f17c4bd291f956ad58c316f1ecbcdcb36d9d4213ca9e97335ebfd0172b03731e720f53274ef8c3e0e4943ef04a7bfc4e92375ee55f230959ce7b33193d3405f4bd8d0f0fa6a34361661994ea77666314e88ca6a546d1df96c2f4b671afd627b09a23ea0501349317a9683ae697d02}
\pessHexLine{edaafaa4be29dcc0ab384f9a64c9a9fe8ef21e39772320f5df56d628e26371cc35707303b0f78ef4beb9ff980365602a98bc37ff8ed190fc7f0d4dfe9f05eece02faf69ffe4979aec2e523d203e99e6f5668f63d80fc690453728d5402847d9adc93a64dee001ce7d0b15142d97f98c4cb838f67f2c5923e4340719998533ac89f1c83e617dead885ca0e8cf0ae60455efb9c55377052d65df374ba454129ec9}
\pessHexLine{09748eff087483a376ce030ebd528bd02a7b00bb6c9f65a6e0ea22c431d11a18f1ac129d6b64a9fe224940ba0b1487af401ebf5049c9f8ec6b90a9f483356ce905bf55b1eef3f5821ffe2f504b0304140000000800000021007d31b53b4f0a00004026000033000000757073747265616d2f5175616e74756d416c672f436f6d706f6e656e74732f456e636f6465642f436972637569742e6c65616edd5add8e}
\pessHexLine{dbc615bee7539ca21791e0159df8221742b6c0c65d17065c2759bbbd3116f4881c89d350a43c1c6aa56c0cb4b9087259f40572db3e42d1bb3eca3e49cf39f3438aa2b5929da6410d24a6863367cecf777ee98793e871b5da6ab5c80d8cd2313cfaf8d1a7f05593c96752ac62b8280ae0973568594bbd96591c5dc9428a5a66d09499d470b112692ee151fc31142a95652d41d490c93ad56a86bb540906dfcf55}
\pessHexLine{21e1d9d3c797cf5f5cc6d14563f24ad7d37017bc9462194d1e46d1b2ca9a4246915aae2a6d7083284db3bc2816f1d35219bf2c90b3ceabc7152e97b23475fcb92a85de3e1333595c966995a972f1ce435ac69fa328f133b1ad1a137fd5cc0edce037ff01d9c01b1e2b9d36b83d7a38f955f46b782197b857a5a82851a86f84515509b32d88d434a280d4eeaea3e865ae6ab042426d84913548e2135595a2148d}
\pessHexLine{e1a3a298cc448d3b6732176b5569c89496a92990e20c790501c451f47a979bd731406f29be628664fd1a90dc4a57d57c5295c5760aca4029151a47c38d16ab1a693a36a1ac749416a2aed55c2183644034fa1a1fab39088d6ad27843908a2c8efaaeca056a1b4c859416281914a25c34622163b66c8dfca36851548aa5ac1136b2a3605cad4aa78019a9667f735ff16ba115efbd5db01aa7f03bfcfbf7a8cae2}
\pessHexLine{2ddc565aa405af7ec14f769dcc3501860b02d5dc54203768221278c96aca266c14b449b6aa14020a85d755b3c851a65abe6910634a149157d40dea8fcca1f195d2247d5a28c9c72a5cbcd10a69a9b2569924022b992a7b0dbe5ca8da481d99ed4ac6800a2ae4722940ac56c5f6796027c14b936a9ec837702bcbb5d255b944fa28961310dd02a9acb4b4c041c9d3aae10dcf85791b01feb92d18df30f5fab678}
\pessHexLine{07dee8b6cc95ae0d69bd2a33dcb8ab6bb00af62ab5e4dc4155a2c960a9b20c2d81cb2bbea815e08f684884af3d137ba9ede1516eaf9dc2881fe29ef0d091780cf6a67377d7d851082c8fecd3611a8ecf73c7e918a696cca8e734a875e8aa647c1c6b5efe73747d24ac6fe0558ff08079cfc0aae11a4f58343aa12c582fca5e107121860c5292a3b8c0d3ac3202ae8dca02e602a1396f0a9871408ca40b861821}
\pessHexLine{5ea23b57b3422d6c94aa661cdaad9bbb3b3eaaf916a4c6dc1307b4550b0a1791c90532556e292b548d4ec9d3d1ff411843c92023f05358b03183c15d1bdda0145a828f4770fb5b61041aee253ac05b18790671652086036d1eefc1192391037390ef46652677f8f21a3b0ad0b1a99c7f386c1de36f63c49d912b7ccfd2dc7dff37cb292e7ca9ab15dca0be2492634bee9ad1e9542cb4441e2892b0057c36e819}
\pessHexLine{96b508363c246e4ff2b5340ec1773ffc19366741e28370e503285fdf4963223772cae0f47389516d1dd7dbe5b2b54f6c2f87cd783c867347ebc348591512c16ebcf740d98dd93db5d45460141853d07564da58406b7401d65726e740b49fd1865dbc4d8117473db3f9a7f080027e0bafaee1fc379060f23449ac325eb3669f920f187a3b6f4ad8d043b890df78d9ac142f56853286f02c5a496af219aa0784b1}
\pessHexLine{a2a0f130ff60b296ce338764b3e9c25f96b8333da7ea85f521911dd8370ec23e2406291c8d070f7c282429dbd78ef6282cd8ed9b718882aacc1a0b75fb6a214ba9c9b4a4860d039f155aaa82d4a7e705ff44b2b55532eb51e5f8d2a1adc61a4dc02b7fe5353435d1c22dbbdabe2015ced506f5675039e806589151602a7101f99a60295566ee16ab630e8368075ec20ac80ce9da88af65523769da5737eda80f}
\pessHexLine{eb19b52137363b63ecc8fd4ffbf7677c471d17b25c987c7cc82a762371e2693e804fc66c1caf25deb14047bcfbf1efbc05330dff7df7e33f3a06eb92e2d7e3aef52887dd7dff571689f7246898549804097f64ef70cce7ee8e1e2429ad914dd9224f332aa0ccb6d536c282931e56b614fd4496a1b9a9bd7843c19d0bce1015397d05732847eb0245d8ab0051778315e078d7643ed0df9f7a7c343b98764e4a1c}
\pessHexLine{d6a2211d0626fab58897f3bea4d58df10e022162853c34903f9ca1c9518dae60c3cfbc6f3faca3df74b62a7e4eb11a58200a3f69d3ec172bf4f04ed917980c05a02ba890ec4f988d1406a684e9752a2fcf4b8cd552e22fbdb6bb3c2ca922fa46ea6a22d764b3a071321656efb6836db0234c05b6292ac52cbecab7353fdc60483e4385a445c3e6632030b501acfe3c48fd39f0e7cdd67186d6cc14719ea8325e}
\pessHexLine{8be20cdc43a2ca3f5153b796187ec63b68ede0744ad1abe3d9bb980f3cde477fc7176ce60dcd1bf7d955ad3825b539d636d86d56ee34f2dd1c704223b667bedb23ccf7f6c41af73d3ab7d64e5d122f28e359322f062ada7ec7b68f1bfba6ab9b4077af59db3fed5e758fb7cc1c0fd6bdc66d202a8eda52ad1577d42a0163c9c9f1f2b4562fde237be678cbbb5d6c77c3b585f1158de326f3aaa06a868bc50f41}
\pessHexLine{b3cdd003d5f1f1ddd85169f1b49044bdcc28cc967c35755a07179a9c832599d73a17374f905851dc7df79d05886fd3b81244acec63cfefd8c16c403ba7462f84e5022f76aff688852341f0988cac611fdf612bbc77a930e415d0290999ddb16b7dcef8bf8474e080ffee0afcdec05d787c74afff16a9632795d89b727b13e6da1a4fe6810bbf67e87d68f4a741e767a1436369c23927813beddb0ffae37a8e3c}
\pessHexLine{9722831c337fd1b61cef16bab301383dd8f3a38e6f1d90be0f11bed6b52f5fd200f246d57282b90bf3d65eebbb145ba873a12517283576ce7e54d471f78867be6152c9d51a8f69db690f9a89dba230cec12358088932ed4e2651390bcd01f2979500df73c8f3762f750ee6bbc16435e4f94c2c243a9b41dd54c6b5c4d436dbbb36ef4e688341c59e7a9f9c44ad9be566636b5e3761dc4f307808a1a2d63cb867}
\pessHexLine{8357ae724e52424201b757ac0c37c1c5b2d557f9fb75ff9553841da60fcc83af68421628dcfde55ffffea76b09da55f79b698c79e6c0c49cac073b94b63ff1ddc9d05578a47f1b2db90b7d37e1d5d8ef27964d11fa096a00d609ad585d9dc1e1eea337d9c5c0822a4753bb89aced7991a4d4b5e4f947a50924f87bdbf9566139edb86826160ba9937ee5d1fbed5df1081f761ed6f9a270ccd7843077f5121ce5}
\pessHexLine{9a6140c267e88bc734fc8a97c2681ae4ec8f31cfdba1e7c0266bee0340ec7d98085f04fcc507e7fea3a3e6ad0e5081df5d1c7b801e90d43bc62141079dc5a1b75569fb8da1efdc87683b6201b46bcc51fce52dd8d9e3d7279616ba2ebe71820ac5287f70f602efc1b79a27bce3a923f2cb4c3727617b27ed7038a6ffa1801f9c76b8e0fcef788d63c55a2b2433e67ee4d9df10d60ea433afa53ecb74f6d47c96}
\pessHexLine{8bb5c406aad23742d3a460308b75380b49d089b0b9a609bb27b09b22dd6237471e174ca18f878e2512eb32971cb6fb1fea9c6bf04c5a844ce03fb805aa345d75738dee3cc9affddfd462f58199c389ce3085274dc95f1c500d5e4f967ef824c1a8822de41bfacdc8524bb1e021dcffea23da29f77ef0cd5bbab9f533769381b1040c2f6eb6d75e6dae3a6187e416e1422f6c076df31c365da3fb63cd6efab2a6}
\pessHexLine{e824c7a3091c932313aff29f9cac30411d2ef5f6d2ec593fef5ef7ced8d0d333563bdaec8e5cfa368edba030888d964ab8903eb8d257c3f6532bfdeaff431b49ff14815e74ffb90e2dfe07504b03041400000008000000210078bd90622f040000030c000037000000757073747265616d2f5175616e74756d416c672f436f6d706f6e656e74732f476174654d6f64656c2f416c676f726974686d2e6c65616e}
\pessHexLine{ad564d6fe33610bdeb574cd1436d2066122fd043801475bd6e1120ddec877b2a16014d8d6da214a99054362e7aee0fe84fec2fe9909425cadedd24480f09647248bef7e6cd90a793626eea9d959bad879118c3f46cfa3dbc6b4abc465e3398290571d2814587f61e4b56bc4785dc61098d2ed1c2ace6628b306567a0a440ed10b883129db07245515283a7f9b55408d757f3c59b0f0b56cc1abf35d65d7467c1}
\pessHexLine{1279554c4e8ba23265a3b028ea6645fb81ac6a633dc571ed9b6aa6366c6e2cb29f0801fb857b64bf9a1255d1867102fcd2d06bbe338d671fe44673df587c74c1dc686f8d6237355aee8dfd1a741ad2a8bd63ef9a95f46fadaca497f7d8affdd2618f2e7ccaa14105f78cb30ee28bd3c937c5b7f01ad7bc5161ddc658e9b7156c280eaaa86eb15058d1626e7760e24269b4036e119666bd364a9ec0fccdcdf204}
\pessHexLine{b82ee98f66888f8de11a2777811d394b860d58b124e7f4c3c2185b4a1d0e13a62180d1595cf886abfd1af0e60fd4f089705116a1944ef0b06803d2b3e2adc59a274c2750918d29bf016d04632c172aec27d025c42e4523e0038a26acca38b16857cd2b7454029849988fcef622052d83821308a4ca230da37cdf054a1691aaa6c41ae91f6123c294e92472e2cd808ede275c978d8801f35e9e4f5b24e302fc45}
\pessHexLine{7244d1e3b7d0c6c70f477a288c4e2aa886e57dd0e7350a59f295c2c55dc21910d3f6ce734d8a5007f07c5fcc0d59a6cf8b690d0241ad0a3ddacf035ca6d43c191b8cba9d2fe0b794dfbd196114431c9c8fc709ee82fad05ed74954b3f5c296fa51885ccb07ea47f576e7a420c370d27d1781fef83b3ed4c6e149a81e822cfdad45022d498c8f7b1ab433616b7b02e14964fefdfb9f7de2fb861168b0961c5cfe}
\pessHexLine{00ec2e417d956602d57c789a8673e2b7f9fc79e2f71e9d69acc0ac0c1c08c59d93ebd6f6aef33df95c7111d24af992969c5c114829dc80f0805c565d39bbde55c7bcf204f6b4ba547e8652eebc421b2da8d9343eb88e208a505789eccf31578253484cd6a077c46aedbc26ffa4c8de8c4f609ab96a942cd2121e47c6474eebd31ea3c7cce2463a3afa5011fa0d87cb293814f34330ecd0276d7eafc2ece2ae91}
\pessHexLine{f7f06accdcaeaae236d03abc6ff57bd8ed340574479fc1394c61b4da113faa621c7ff13b5cb9f9ae74e67898bf17e09f26fcb173b090a99bfad808a67ee129e7ed29a63eeea76daf4ce5df8457ca9a32a8cc26957cd76d6d574c8acbca3daf0da4dd2f22cdf8a6e87a5a2a9b8bcbf44103594fa6d1412df5f59675de1025f51aed55db772930eb3a97fd0f9ae87d7c099939c4e0ccfe57db26ef7170d7767544}
\pessHexLine{91f48e91ab26f4156f62a3773435b880e9f669b57224d2476855a13bbfe279ebbecd405017ff7aff868b68e9282bcb171ef8660cb9848349226ad7aaf743443ae80ba9d0d32596ee037ca0a7c32397d731b12efe79b4fa65c7a4da82fe5f4aa253821e0ff1dfe10b240c654f95ff00504b030414000000080000002100f9a9e0026e060000451900003f000000757073747265616d2f5175616e74756d416c67}
\pessHexLine{2f436f6d706f6e656e74732f476174654d6f64656c2f416c676f726974686d2f41646a6f696e742e6c65616ed5584b6fdb4610bef3574cd18b04d84ce0430f6a1d40759d22401ae5e19c0283589323695b7297de5dda561ed79c8bfe815cdbbfe55fd2d907a9a52c4bb28318ad6138e1eeec3cbf6f38cb47fbc991ac178acfe60606f9100e1e1ffc00af9a029f23ab53189725b84d0d0a35aa0b2cd2e43596c8}
\pessHexLine{3416d08802158c6b96cf110ed2c750f21c8546601a0ad4b9e26724c50518da9ff212e1f9b3a3e3176f8ed364dc98b9547ad4d982136455b2ff28492a5934252649dd9c913ee0552d952139264c538dcb597a246949a0303afd9519fc4d1658a6b4211537f36ad33985e9cfe479fa5670c3d4e288abbce1261d17bf4b2e4c128e300a7a77735b0fbd6aceb879a978c50dbfc0bb19d3e9a446c58c54b7cadf33a6}
\pessHexLine{5b8ebd4656f2f7cc7029ee7874abb88d277d59b21c2b143b8abb64ef261abcd939f0dea197a8aac6ec16f673b6908d49c35e7a5c11c80b2e663b5b9e2896976d6cc9a3fdef92efe105b3e000e655e89634054e59535a5d016e5032316bd88cf87122a753597260a280a317931362a861fe1c5740e2332e580946fe419c242a0b608a90a8285e2088ed9f5b5c12875d06126e195edbea1470b6004e3eb0dc34a4}
\pessHexLine{20f8043553ac42438c97de394d8f50cf179ae724a617da609526c7174806822e5b6920d5640f840f910b6d5493db54c32585b454954ba92891b62e89cf110993368dd6b7f3862b4a1068b48e18b4042f9d015736d04d5d97dc7b6f55924f25aad4b51441ea35b5298c0bd251d8228164a4c8897c84823332acd17968cbb30faf7d3064bcad47886566fd08d90aaedae4e015a5aef46e7475e812754971503dc8}
\pessHexLine{afd0a948699be4b18d21f7017dc86543d91b596c7c820fa5831d8cda103c0cc1097d4a807e062c3a3d82a85945eb955d01af6cb893148c0e2946b2a072664b115b7105bcfef237fd3a9ced4157f6eb2fffec01b6e4a027d2e01538497794963ed2a3c7f1e1139fb8a02f0deb5b547e845c4873e3b05ddc7a52d3ff4b74fd1964e8b33734c542034d5ce944871b0d24b5e217161f04d28a392fb3f664e6f48cc0}
\pessHexLine{fde31a9125f0a486c3de539b789bf105bc69cecca2c614af0cadd15f50f292ea5f3695b0b99d536740af72106bf1125678b8a2bf777eca45e6eb63977ffaf149b41254d0a2039a26eac1bb48d31e8446dabead5239b52d35a3cca8c51e1c13792f527dc9eaccc59211e44f3db74e882371b398d3ec6079e36bd0f69e36717b44b3bc6c6c8e5d7f25eccb86a68f02744d8c7505f48da8c7305f0216133ebbc9b8}
\pessHexLine{ae3c7deab99037d3ef5ed40b9cbd49fc48d7305de2d29736da5cee3d18439dcf1dd6bab369c9a7a6ad3d0c56c1a090d3a478b5b49cbae7808a455505b5940e97a365606d13180edbf807eb8d761ae01ee637981d06c5ea12de5d7ffeb35ffde8dddf7995c55e399eef75be5905abce35fde72c38eb4e9eb6e99662a6e0a09ffcdba2cc60b0327176616594c5ce199fcd7b69594dca5d625a666345ff79efb1df}
\pessHexLine{2a4fe346ffe018b4761f1a80dee6ff117dfdd7d9369445d25f85aa35efd7d34deff86f0ea20dc4ea0f11c39894b011635fe3d016a72277a232dc8fd8f76d0777c67618217ef143f9be7fbffa39dcbefaeaf0c9c20f1461645f5e32404e01593e6fef397698bfc7d01029fc0f8d0d915787bd9921daf83653839d1cd5b4f4a599d0bd2fa477cdf54fb98f0da13edda8375ddeb34249dd352b0e62e5f2e45587eb}
\pessHexLine{370ca4bb3b6a4aa8bf45ba940e1fe63e95440468bfa91cdb5136fab012ceb46e064706d3461011e9fa71eb9c3784cb392ab409f7aa6d09578c85346f0308e9a89851fc2ac3734071c195146efe1ef9663458ab36f3677a07b2616a14133a1079b0fb94ddf3c7c1e5adee785aac21b505a928e8861deed6786515707bd5ee6effed35fcbcb19f212e09ecb7ddb5a38a686acab251394e424d28f4199ac95a20f9}
\pessHexLine{fc900254b5fde412e0d13b923eeb6f5f7ffe0b7a1656043aa5cef957cef7d10a62ad8e2dfd8444ba32f4b01bf9df436f3fea16c54b35bb62b99f2faf279e882cb663d0b4281facbdceac26373a39b4efcbb52c1bafa9aa77ae1fe43a875b5aad16f570658544023c69abdf757a0a49cee3cf6958d6d4a37c2c02f7f7a70a31b8d77ee1d22064076296e7a835b5db0b6aac9c181cccf8fe5c605e324598b7b6f8}
\pessHexLine{cd6f4adec853b2316e3f2b0e3601fbae79a557736d166b13eabac83a9e85337de965eb8b71ea24d7d1c44ac7f00ed3dc53566a4cb1e4344ec77a2679de288522c754c8cc69cd7c6a32d96df5fb6db74c7d0945e1fedcfee9f05f504b0304140000000800000021000347c36d480400006a0d000049000000757073747265616d2f5175616e74756d416c672f436f6d706f6e656e74732f476174654d6f64656c}
\pessHexLine{2f416c676f726974686d2f41646a6f696e742f5265736f75726365732e6c65616ed556cd6e1b3710beef534cd1432414a2531f7a50e102aa6c1701ecb849d35351081477a465c125d7fcb1aba4b9f601fa32bdf751fa241d92bbda956cc54ad043eb83219133c3996fbef9462793626e9a8d95ebcac3488ce1f4f9e957f02a947885bc6130530ad2a5038b0eed1d96ac788d0ab9c312822ed1c2ace1a2423865}
\pessHexLine{cf414981da217007253a61e592aca4064ff72ba910ae5ecc2f5efe70c18a59f095b16eba7d0bde20af8bc94951d4a60c0a8ba2094b8a07b26e8cf564c7b50ff54cadd9dcd09146ed1dfb8e7bbc36252a4617c64a5fd56c56fe62a4f645ebc8a9847fcfd922fb966a673f6ae9b9ddcca51541face8dbd46678215e83e35c03936befa48e727cd674298a0bdd4eb6d82df1ba33ec6efe20e8f40e5c672a1902550}
\pessHexLine{3be36bee2b2597ec9c7bceae83f2d2a167d7bcb934aa2c8a93c967c5e7b0c50dcc8aa8b3e264079a7b794764cad038b8a70e99e0c1a457800bb27745f12692cb2865ee2951629b50c149a3413a0891a546ab0d7803ce53bf8143630dd11814966b622fde067ac6680614a7e0c207ae28c81d5ae2b1c800c7506bd4682940092b6b6a0a8a5d7e9d7143d17215b026c3af0b72d47817dfa825a5cfe136a0dd408d}
\pessHexLine{1629a3250a4ef9a5d9a066aed153e142711b411856c8d254685ea3a349c321f25bde462a938dd182e81d3c5f92b743110b8b104fe04584a5c49cc264651101634b4118634b49a5600f30a16d690845c4b3cbbab76340f9b4c349ad6a93bda490892430ca070ea690f990e830866901f4d7759ab5c6ec36970375b4028675e33763f8fbf73f9e326d9f1953d8df801172ce49c1d54d13fb94084004a4b388c5d9}
\pessHexLine{37a04dcdbda806a77b8eaf529dc739c5060f2089a6fb67d9b0ede471511b8b0d6f932f654d521a3fc5d88fde64a79ab43858ac2344bb4e8fde643accca52b6e4edc685064f494fd8a94798b13216b86e21cff4697b73900c51618ee442363dcc842f3e6cd91101ee2b1a2d8aeccd65d0303d83addcd4b46046fb441d1088ee176fd19a67d1cbae547bc4cbf2d97e9c78088b0c63949e56327a7dd89505477a93}
\pessHexLine{3767de8281b4f3c110662d1a62a9b0ae3909ed60be177dfeedb6708be43e37eee0d4259cdf2519a79b97dcbf87778a6fe2944f3b25b9cadf93d1fbe430ea846f0abbab66a737900375ddec9c58c9d75159470ff3dd423e667de667c91bf6a9d3d5d345ed1da821cb0d39f1a6211ddd5ba4f9f101305d291f4a27e7ff7802f1f2af3fb326668cdabad3fb241c3e8f2280a8b85ee30e5799230d55e869be46193a}
\pessHexLine{4afeb08ea534b2908cdab537eb1f193e3866fd788ee18c08197ded3dfcb4cb99875116bde3cfd929d1fdb812f157a23b5c7245cb1e95ac6134201bbb1122588b9a64419b45e2484bda85d95e0d63b2fe789c27eae6c9bdba9d275aefd4fa49193a5dc406e907a9169bf8d1579f304e31e02239ff0fe789ab10f52769db79ae614532b888bbe0cbf176ccfa797ac2e1b8317b18e4f8811bbe36fc72341dff33d4}
\pessHexLine{25e2a57f877f9cfd03504b030414000000080000002100341f34f2850500008713000043000000757073747265616d2f5175616e74756d416c672f436f6d706f6e656e74732f476174654d6f64656c2f416c676f726974686d2f5065726d75746174696f6e2e6c65616eb5586d6fdb3610feae5f71c53ed46e6d25b6810ec8966169900d05fa92ae291020285c5aa2646214a992546cff81fd80fdc4fd921d5f}
\pessHexLine{244bb195c45bfa2550a83bdef1b9bb878f7c348ece65b9512c5f1a182443981e4f5fc1c72aa56f29296338e31cdc4b0d8a6aaa6e691a477f504e89a6295422a50ace4a922c294ce363e02ca14253201a52aa13c51668c504187c9f314ee1ed9bf38bf79f2ee2e8ac324ba9f449130bae2829a2f151141532ad388da2b25ae07ec08a522a83764498aa38e3797c2e7149506174fc3b31f49d4c298ff18554cc2c}
\pessHexLine{8b2838104cfd899d74fca1a48a18a91eb6ff582d98b954ac6086ddd2ade33da752347e8db8ba50f167c10c519bf892aaa232c430297a83d68e6fc9465626fec472414ca5688fc367c378fc1b13977215bf6602a3a037d35174347e16fd00ef89cd18eb7d4b95660bac5a6ecf0ed2d591292c6dc289c2ca129557059e166e09af286e7085754e69462a6ea0b0083fd7401253110ed723387fffe10a8848e14a66}
\pessHexLine{99e40c640045c3926044ba465b285b07d6b4c0ac59d20a8ef5ca3167de04d73160586cba52499969a8f0d1f7db1a535cb07c4c45ca08a2270c55a5a27e6f044551926e40ae84b5db382797f4085b36e155ca440e5985d8d57942b9b430bb2e15a4a01a3b9fb6916dfac996106da448b023f03416454d13772884796c53062557edd382ccb6392070fe006625c7df6c2f39f862c0d8bfded0752935fd52371342}
\pessHexLine{0e8990a6d52b700217df2a76ebfa070621c7a63362b7a586e93076b58793d3086030e8337c8393be761b5a17a388d030f001f40a87770ab36158c77d001eb78fde14c5b0c603936883d1544b3b50421709df9b46fe4905ac10e9ba695c612c3801124e8b823850e675f5e63273609cb80c1dca7153d9d89ac22984b1abc7350e3e3be89e62c7e03ec992889cee7829caec410f80c1a3d6137d07694c748e1efe}
\pessHexLine{ec3dc1ebe33e3e07dcd3d5c2cf6962eaa9c399439ec75e4ca4304a7237c31832a7f5e48f7c2d489ab2503cf88a0403d3affb6bd282725e129cea41bd75d8f6049cfb3014eb2efccf6e82fd28387c41445a8bf56e2f9bd775c13226e609f68a6e6c7efee997d6aab74743e4cc792e09f7fd9c5582ae0d3860fd42e3e12b6d775119df0e379709f66b0da54ddad20d9a9b861271b4b7149a48441989cdde320f62}
\pessHexLine{46ca926f60b0f0a3ebb1827ffefafb7ed4bcb905ca3f1d8fc2d23102e59f265ba41c25b7b2c238bd1bb4dc0ec0aa6e605bfc5c9da97c27e356f88675f6f74f4868583f4d86c30789f6ee4de5b3b9c43506d798ab364424b49f72d787f3ede470be9dece3db637bc0c3f876d2e1dbe69476c81b7ad578e5711aee9b16c9dad4ed4dc6a909d7f4d8312e3417f46ecfae1f47bc83d807757a099cf4b9fe500efba9}
\pessHexLine{78fd7d787872200fbb0a3c310f4fba3c7cb5bdf7ae433532ce4acf21b66a38580c0bb2701aaea1923da568cf8b871b068eb9ef12edbacbb2cec673ab377fd91ef5ed5cbb970793a65beb90e6038a2821a8a898e5d55a413a54fa27d478b3c3e77476f89cce3af3d8ea9457f0e3a1b33aeb6a237f8ae73d0229fcabad00c6ef33c870aa1ad4c65edeb675d36e7f04981ea9948275ff84ee43bd73a93465f4011c}
\pessHexLine{249daf257bcef00a5f361171e6f09e1ba056c74f1096d261efb3fdae6cefe8e4a99badd366df6e895a17986d5a4e1694df695ab7e66e2f1fe6497867f608de99d744a35670d3a0f7e5099967d6cb3c9d49c316f3bf02685848bc178286d24e11a2fad3e1230d3b31ad123bfa46ba5ef4b2aab7f3dafc64142b2d3f654c69633f9ae4566dde61ab3d8df6ecc6f98d8263571fde79e523bca863dc2716bd69572a}
\pessHexLine{06b7efa41fbba2a4aec28e946c3e87cd5251fa4839b907f53d8a72b6ab28f700deaf09b7eaf245bdd4e8cce97fd499a35dffff2538f71c685773fad9bca75577c567fd34b532948ad4fde9ffa5e05f504b0304140000000800000021000770fbcfa00300008409000035000000757073747265616d2f5175616e74756d416c672f436f6d706f6e656e74732f476174654d6f64656c2f466f75726965722e6c65}
\pessHexLine{616ea5554d6fe33610bdeb574cd18b0dac95dd1c7a7091a2aeeb7603a4dded26450f45b1a0a9b13c28452a24e5c4c09efb03fa13fb4b3a24f569c40b170de0402247c3f766de3c5e2db2b5a98f96cabd87999cc3f5ebebafe097a6c03b14750e2ba5206e3ab0e8d01eb0c8b30fa850382ca0d1055a58d542ee11aef3d7a048a27608c241814e5ada721469f0bcbf23857077bbdefc7cbfc9b355e3f7c6ba657f}
\pessHexLine{163ca0a8b2c5559655a668146659dd6c391f50551beb394e68df542b55e66b6331ff8e11e43f0a8ff94fa64095b5618201ffdfd03b71348dcfefa9d4c237163f878497346aef627e97bfabd10a6fecd933cec55f7ec4da686f8d5258bcdf07b4fceebc6da427a32f3df6b3392e8772ff24ea4b8f8cb1d9d5e28bec4b786039c4d20a0525ef4215fa02661785f298b2c00fa6b1c4faf25668b733b6cab2b7a210}
\pessHexLine{95b0c52b101af059480fb2a70275e0024fe4f74051b09c5ee85261082fe0feb7d57b10361e4d07cc68e0ec9248c92524794048164cdb1d173f23567b8dfc4ffb0055e82328066f33c95c891f39110779135914b8138d0a75298d6548d588691e75ae45858e6707c7756b49879a856a2d62adfcdee2e47c7564de8df64cbaabd2984d0e9cbf6ba32ec2ea01616d8c2d4807144f7b6459037c827d5bd1f822a7b2}
\pessHexLine{886b2ef48dc79c0ea44bf81e251562ab70f398e0ad461f2d5203bcf9133557df0b0a85e54eec1ad57782b4544d1172851dc733f632da8798e532a0308bc961091fb8e7f301770bb1930db0601c709758992cb32df9af01d9bc5ae518db6aa48df24f2645a5827efb3b3ed7c6050e55cd60c97fb4c87089cbf1474780db1e4945e3604089c63f7ffddd357970958032ef68c1cd3790a7c3e04dda3a25f9711c73}
\pessHexLine{9d6202cbe972a4bc0ee200c7d2903851469c0e363728c84961631ffc44eb500bcbc2645d4f594f18ca414a638a83c25e203769e019722f0970e0985aaa8d0e03d7f8204370984c2bd2de44475046f2e0f7b3fb2a3982364061746847328d6abc670c94ca6c393e4ae03ce3be3c4b982581b7c4e791f9af9abcb0c7cece6136682046cf738b25b9e016a795e185f0779281e3c3bc3fc3ec54376dab6fc3eee6b1}
\pessHexLine{a103bc99e7ee585510afb8b7efea972b9c4684eb18c34e6f809e5f0c9b163e7e10fcbb8f1aaca9b3f1e4a96c88ba6c44899d974bc1eda2d08fcea7e4e8aaf96f63952e896584132ff2de1d92029737e981174656c7ab13590ed21d79598822bd437bcbe08496217034c537c30b6f0c52b8e99f2789c3c6f09665ecd9e177cee6ff05504b0304140000000800000021003e51f6d2820500003d18000036000000}
\pessHexLine{757073747265616d2f5175616e74756d416c672f436f6d706f6e656e74732f47617465732f436f6e737472756374696f6e2e6c65616eed58cd6e1b3710beef534cd0435780c4243ef4a0d44165c7290aa44e9cb8a72030a85d4a62c12537fcb12d0479803e457a6c8f7d913e449ea4c39f5dada49562a345ea003160432287f3f77d3343fafe283b56f552f3f9c2425e0ce0e0c1c17770e64af68cd19ac04408}
\pessHexLine{089b0634334c5fb292642f9960d4b0129c2c9986494d8b058303f200042f98340ca881929942f3294a710916f7675c3078f6d3f1c9e9ab13924d9c5d286dc6ad2d3867b4ca46f7b3ac52a5132ccb6a37457dc0ab5a698b72545a574dc49c1c2b5c924c5a437ea496fdac4a26086e28cdeda2cad2018aaedffcd01e639a91230c371c232f042d58856a70431aab5d61b9923b6ddee4ec0d4cff22b9a57a79cc75}
\pessHexLine{e1b8fda4b55b8a4f8a423969b99c93934b74ef36075e32a39c2ed80ba54496dd1fddcbbe81276c469db020a9e5970ce618bb016aa15e2c0d2fa8805a19ee433759768ecc28933c6dd00041e5dcd139830532e95ccd664af0211c9f3e3f072a4bfc05aaa7dc6a0c1210d4d15b87df3217c326804a9184459364e41918e46c81260aebd0015a4d39060a571c59ed094af5dc79644069a434c94e90d2e90c32d88b}
\pessHexLine{41e58c8529721b82b561f0046d58ad44f88cb6e7ccae826b4e64253798abc2c67272b2d56b96c6b2ca0cd18342b812f30952c918cd6a93a27153e309ea232121654ad342f8cc15826aeacd01f7256a2997a1e44a5633fc23ad5806e7e61a7134a81ed835e62d824242bd495a318335ccba607bc2e2969205d68db3748ad60c8b84cd2ea9e661e55de0018ce194daf7900bba54ce7f4d8a9ec5ef4168e0d93182}
\pessHexLine{5003a11f24285af840d54cfb1071c9af42c91111830647f64ab590c5b41040cf7f78cdae31dbec4d53424824309845c1cebcc6495de36acc4ede6a1f432a8fe7cd4a1ea40d3c1c0c32c09f3c213986a7488de83de4d1c971132509a4889203d2fa0a8770308071d0d3e9331d4fda9e137a42e5f7a149dc61b6e31451b3172daffa34e4a413789bca41d21cdcf9f8e18f99937001878f93df43880b1771f1959b}
\pessHexLine{4625160d32c12bc8fffe0b9d0a697838f0621f3ffc0979ab25a4640dd850a257e81bf88436d531e31a2bc1d3d0af36e5d0140cd24ac97237a28554eb50366a7b616ab58f5bf31f7ffbbd012ae29b36cefa104d7b9b9076897176a799407cbebab8bf03ab9e226408e4bdd729bc61f2f74d90006c18bf7eeb05a6cbb4e0975010049bd9780300837da2dd9d717951e02c3051e2fb478f3b4b51deaf191c25177e}
\pessHexLine{8ebc8f099c2e935edfa1ae1f75ce848570861ae3aada07b846ad34067c77f02cf23d2105633aed770875bca8f8666a173875365afb4e9ad9a8bf8f6993c6d2511fe7d638659e6cf16f1208d86848e2a12476c9262e411e4b635bec689bd341e13e464ffa291d4dec3b78f405d74202f553e53019b6c17e51957172cd0a675918975bf3d48ff8e6f2bd7dc50a090ad5b06378e27b20de320cc2fb3c7c0a000cfe}
\pessHexLine{9759ba7ea5ed05bbf1b64b1b92eea0f98e6b41926d034ade76075b37c761bca99852e3bc1ebc6cb5d7daedcbe0667ec328db93d83d932d66f34e4eb77f8bcde68017cdb5712d196de86bf1757ceec1ab3333ec42b31568c395ba16be00bad984ac190b9f46edeb94b8439cea99e6ebb4da422b98ddc2671d818d4c77b2d94d500f272f19be54db8ed1f3e60986f9d4f9a732bbc65e2ec2cbb67943af4e30ff42}
\pessHexLine{4fb7183f43de4022ab605545d73bf845103e5626067797fa79be3e6a9a3e9c1cecefc7a40d070ed3b8edfefb81b48f17c82343706c93b7f129ba8f41837676e7240ccdee5b6ad00e7f3d1311cd09d4fe465ac671d0879ccf98ba92cdd81d457385c22b2897defe4efce2845801b70bb4b576f205bd84f234023700bf75afff7c5cf00eef23413363fe5b1eb463e79654d83f84be0ea09b137535f8fbb9ba9de9}
\pessHexLine{fdc32311ebf623e4f3513d85bcc17626cbf067ebdf83ff00504b030414000000080000002100443dc0574c040000170c000046000000757073747265616d2f5175616e74756d416c672f436f6d706f6e656e74732f47617465732f436f6e74726f6c6c656450686173652f436f6e737472756374696f6e2e6c65616ead56db6e23370c7d9faf60b72f36102b8981f6c1408abaae512c90267b499f160b43d6d0}
\pessHexLine{b6508d34d12589ff7e49cdc597a48db3d83c4c3c1275481ef250733e2a66aede7abdde4418a8218c2fc6bfc2c754e235ca5ac0d418c89b013c06f40f588ae2131a94014b48b6440fd35aaa0dc2585c80d10a6d4090014a0ccaeb2559690b91f657da205cbf9fcd6f3ecf45314d71e37c98f4bee00e65558cce8ba27265325814755a121ee8aa763e929db4315553b31633474b166d0ce22f1931d0820dd12715}
\pessHexLine{b5b3456b2f29f293cfbcc955f4ce182c3f6c8803715ba397d1f937b87df9fce921e4836ff57bda218fe20f8eea1faba3f4db99f62ae9f8aa39bb101f8c5458914b3193d659ada479f5e0b5dcba14c567bdb632264f453f1ffd54fc0c3732ea07849a8306694b98dddcdec1a3f325ac9c07d593d89814c51d351839333900c935cd4652db40cde79150544cd2009132ba4f4b1d5bf035b3935dc447d71a15ec2d}
\pessHexLine{9cc1a38e1b583a7ad49b6de084201f0d50b3186c646897d61bce013804475ad196ec6459920969a4d8c53a6a3cbab608a0d92fa9a3c41ae9c170d2afb185aaa4f28e44d7e5800559688f601b6e988c333aad4c2ab55d033ea0df42c0fbc47614022d102467d639505b910566658581448bfb45c9353cea4e327556512ba52897a4de808d5ca84aa31c24734671a0cf9538e4c8adb2ec8de3357caaa50d745600}
\pessHexLine{45f0fb177a7701cf72cdb4d2714108496972f2b55342892b30b93f60d205daf40b8c6172058376ad6f1ed13a1e0f85ea3a70d7940dd42ef464d546da3505ded70a9ed5aa294837c1ba0c476d584b1974c809ed85dc977740e8c4d9043ea13443fadf8aaa13619b9cf0b8d621d21c9d5c15706c44bbdc204fff99ed7bde9ddf27fdc079876d551108c0e07e158f8ad9fb1d58a66f3c840bb8841ce4b0a165fe84}
\pessHexLine{2a45cc726d4473ac912c86ac8e2c0e264182c5c77de6d81aa2fb17ed3135aa192730705e2a439013b8cdbffe76251245c78ce54c0e47115d486b1259dc54b95f2b3e081d5cd72dcca3a1b2adb40ffc0a4133f047266c1a3bb3eed42027c970b77517c239d1c3fcf89569b1a8f51d11f0fd60977b60952e4b4ef44d60a37db843bcbd7938f95ec200443b59066c994b22a635cb33cfd39da65e8414caba38241c}
\pessHexLine{9107d78c7be8ddb19edec180fe7259044daa96d461febdb36dde1b8e9eeded04dc0d48450328b45f180ffd9c6f73714a25ef69f451b68d8ab5a761c47dce77449e5dfb6d4a174825f7fc65e52cdac65de4911aded6bf83aeebbb438de244c6baf33c851bfa01be88ac1db1d71467f03f6b4cf9ab065fb9cd965b72c1fdd2b3a736347f2d55c0f35d916f564a354b3fd3d8f2d75f1dba2710025d1fbd9669a868}
\pessHexLine{579e4e61a2ee5c102acd911f44a33489922de7cce79f0df02a5958c0d56f7039842bf8e53903b716db0fd43aa7292d31d57c3648c5179eb49c3067cb6fa4316caf6292584bcde1957652f2b96517ca251b7f4cf68dd632de0b62bba22171903a95323f5ebdf7bf01504b030414000000080000002100cf66c3f44a040000290e000045000000757073747265616d2f5175616e74756d416c672f436f6d706f6e}
\pessHexLine{656e74732f47617465732f436f6e74726f6c6c656450686173652f436f6f7264696e617465732e6c65616eb557c16ee33610bdeb2ba628b0908a584973e84140b670026f1120dddd66b3e86111189434965950a44c528e8da2d702bdf60bfa17bdf753f64b3a2425c54eedaedd660324b049cecc9b376f86cce928ba52cd5af36a6e212e12383f3bff067e684bbc41d6a4301602fca6018d06f512cb34ba4581}
\pessHexLine{cc6009ad2c51c3b861c51ce13c3d03c10b9406811928d1149ae7748a4bb0b43fe302e1e6fa6af2fadd248dc6ad9d2b6db22116dc21aba3d16914d5aa6c054651d3e6e40f78dd286de91c93b6adc7a24aaf142d4994d6a4df318b8616a4d54a082cdfce0958faa641cdacd25167cb288bcf637fc925d3eb1b96a398c842955c56ff865b637ae902dcb0b56a6dfa8e5792d956e3de407b0d0e08d265f5e96c8e34}
\pessHexLine{786fb9485f71f9563d74f993353751743afa22fa12de905e68554031b03a6a1cad6099ae90944482509a9443dac8bd3d1da505fa48c588a23b128bea9de4bc1aa12c3993201ccb06982ca199af0d2f7c8cde10965810660386d4595827b9c8b01a7b18de2e2020a7543ab89b7303b9e66585d074ea365eaa43f4703e521d2130a35f5c2221d658716349fd0fbcb473ef3c6c98b669044787d171ea152d0987a1}
\pessHexLine{2ec10d1a69559162eaa6b52ca7ce30049a2be9581cc11605ac2c099de95d5268561ac0152bac587bbc434ca1aa8e963d39139a4e3902eb9ac162669f88ff1573344e372a023f871c3378cdec2f11d04fdc07e89c67407a085424103359514219dc2213f43577ead83c021f7ffddd7f3b4f20f3fef6c180277182e7b86371e88674d1baf4ae691cad268b962fbb383e7202173e06009fd11092770f2a9ce98075}
\pessHexLine{211278f162d776889c389e65e707c04d0081ab14570dc443bedd6a025f0d07ae1320cd227c0dd905e46b7230674b74c580983bb8dbd4655d8423334c974ca454297bc9ed8031fe916b1c07eda464ec6dc107f50670b12bddb03fa00528e6941e71bed1e9e4ad9af89e3c08caff01e25d78cab46b2fd704d9210efd97946cfcf7c76c000c0d3550923ae7c32e3727ae1cce684ac6f79d8daab162feb37e800f3d}
\pessHexLine{92b0ebfb10f6b33375b5de6028408bb680ec93ff8913ca7d1809b7e80de982f12ddfca5098a1bfd71c058d05124907891054cacd0f25bba11646ee303b0f9d08fd75f08c3321e83c7e2f391d5ef701a85ea1270e957f929a755df732db8f7ce718493aad0c0df33db39aafd281b778d6ca4f4caf8b9783f5738e97ff36621ebb562345c23e215c59f0a968f5b02f112a9e686bb93f4ff8761a3d0e837f5075d4}
\pessHexLine{004f425b1f3ce408f79116211bc20d9ba8a94047841c94715cd0ed4a7ea68b6d600442edcffa4bcee5e8b1ef40133f15a83bb8579e6ef399eebea407d95f7fb3c001c9f5a0f7c74eae081fb9cbd7d3828ce8d5e79e7ad956eeb4fdd79ff436ca8d7d5cd99abb01c77d38e891957c36a32929ddf83a462b1f7ffb6320e848bd64bdce5c8fe2a27533e965c8273e7c1072f9937b40520ade45f234556e718a8b69}
\pessHexLine{f8476fc8f204b6d65d50ba6ee8bdedff6cbe56ff06504b030414000000080000002100e8f0af14dc030000790a000042000000757073747265616d2f5175616e74756d416c672f436f6d706f6e656e74732f47617465732f436f6e74726f6c6c656450686173652f4f70657261746f722e6c65616e9d56cb6edb4614ddf32b6e512010038b4ebce8424016b6e104025cb7711d7451b8c490bc94c61eced03343}
\pessHexLine{5b4ad0efea3e5f963324458b968dd8d6428f99fb38f79c7b24ed4fa36353afad5c2c3d4df2980ede1dfc469f9b824f59d4091d2a45eda523cb8eed2d174974ce8a85e3821a5db0a5c35ae44ba683e41d2999b3764cc251c12eb7324394d4e4715f4ac5743a3f3e39fbeb24890e1bbf34d6cd865e74c1a28aa6fb515499a2511c45b2aa8df50810da37d5a15a24732d7d543719dad0eeedb1b19c1c0158f24978}
\pessHexLine{4ebe2058d8f5a68cc024af0fc6b166ed5d722435e24e45c6ea44e7a6907af144d2172f559ba9781545fbd35fa25fe97701262ae1652e1489a200a781c7dc686f8d52785b2f81298a2e409801f1e8a6705dd58d4796c1a769269c74646ab6c21b0b5a57ec5a82db54321ddb0e1ae59e8be84e5aa65ba11a4449e855339eb4576b32651ba951f89621af50f26bdb8484866a905ce4b969b4c78c4934f7e49aba56}
\pessHexLine{b2ef06ba16eca90404818cdc37405a70291ae5a79090152dc02cf1aa16daa16ad28aab45c50e0bc35b54e1d4e87ec84c05ec798011489bd2f123c37793b6acc9acc19494611ccd8f523aed28b5a62b92105d0c64855a61afb5074ecc0056ee96ac29337eb9552c7008366c80e613c21cfd12625eba29fdf1d0eccf50f6232a81966f9a667426fc7f305617b0216d461f610a1d4784c744e805869ed139148869}
\pessHexLine{d28dd8854c0ee85fc4c5f8d86f12cd3e204b96d486251036f1ecfc91847dff06ccc30e7492493f87d0ab0d117108a5376fda96f4ecec0e70970cd5759bde434920ed06fddbe1701ea6620572dff702b2f5b294a0f169758675fe39b97f6c16ff75f4cea8b7fa5067f2b9c9c2b2ebb8e3f6c17d624ab8d6ca5557ad7b9f14522cc242d2e449f91f806a61c441df75af81bda37ffa72155769d3f5fd644d53a7b2}
\pessHexLine{2c2ffb305e799274b5116e9de6e8e16829af308ca40fc3d5f7ffe1d0ccf9e160dca251a9807fd77bd49fc0309b13e939e59b5471e9c996ea7228e0f0dd0667c1179b3a0e20bbb4cb511b501ecce19a2a5472b2655ddec704743bc53634760591781fbf3d6ab723b3adbbf090afdefe97d5d8f2c056fe789ea7b660af073fa2f87204235f6235786caa6169fbd37864307abb334750e51c9c9fe09b7bf39b433b}
\pessHexLine{8fc90b9ac4d8acf7a31a4165f07995223b9def51fb9286bd0aef342fd2f9e52304fd949bd18ec81048d794d2f25a46e3e68f2f0dbef6539a9c71e2d65515b2e23dfacad604643beb776f95175aa3fb8704d3bdd41bed471abb23c01b028689a3ddc597d7bdc7af4783b42ebf7e163b7cb33712f1591ccaab785bc92de21e52f7581da0de52208e22fce3689fb67ff27f00504b030414000000080000002100f1}
\pessHexLine{de37a8e60400008a0f000042000000757073747265616d2f5175616e74756d416c672f436f6d706f6e656e74732f47617465732f436f6e74726f6c6c656450686173652f506879736963616c2e6c65616ec557cd6e1b3710beef534cd04325c05aa70692835207705da508e03a89ed9e0c43a0b823890d97dc905ccb42d16b81be45cf7d81defb2879920e7ff6478a155769d35e042f391cce7cdfccc7f1e128}
\pessHexLine{3bd5d5da88c5d2c1800fe1e8f1d1537853177886accae1444a089b160c5a34b758e4d9054a64160ba85581064e2ac6970847f9639082a3b208cc4281961b31232ba1c0d1fe5c4884b397a793f3cb499e9dd46ea98d1db777c115b2321b1d6659a98b5a629655f58cfc81282b6d1cd931e5eaf2442ef2534d4b0a95b3f977cca1a505e58c96128bd74b0a2cbfc4928c05b7593acc288dffd4017d5b676aee8456}
\pessHexLine{1f4bc460fe8db7ff4109c7ccfa54185e0b97bf968c6349fef309f915b83b8e871cec79f041f333b6d6b5cb2fc54231571ba2e970f428fb02ae88614ea8487408b4256efd77030a541e15d00a2cd50e77b4c2ca99a0f8e05d3d13ce66594210982a80025a200561100a619d50dc9187b5159c49a8b4151e560b7a4edb94a4a52f702b9dfb28b2368a39c5305a103db0d286cad097b0d49cf9dba9200d3e03bc45}
\pessHexLine{b306edbfda80ecda3a2ce12d6245b053e16b6a00a1e8e6ee321fa475e42987730d0a57fd5cc3954ebf45e5ef147ebda8b96f1c5fdd8a9568a963b08faf2fa2ed1a2253ad7c32b563336a1d8bb19ab25b664458f989eb9a021ec339733fc3a04960dc788e5c41b01a76c70629d606e631bca0168d563068011f3739c1fb5f7f4bb6f77879e3f923e3e6fa7c254c4bfd30ef303b86a3fef1e8f0fed3e9b2edc359}
\pessHexLine{65c4ad07b7c079af0c62fc47f0fe97dfbb4c60e519ce808878512b181fc3a3eb14d441f27f43bb42fdf8a5df9cade90322592071eea2ea8125b6c2ce5ca82927566cdcfdfad9f3de52b4f56b96fa674acd936584a12469830d98fa490bd5e623b12c59575e16068294f5aec96c08e310c340c6e60b18058b0d88820d6c4139e870daa2bd253a7aeabb6a00e9320c36b4f2e71f80778cbb8db472bb2ecbfe662f}
\pessHexLine{cdb847223182a049e129f0de2aa41fe269c31dd5fe284a450a52c7b7839a9b9af75d8dd605314952e033b439505b25890d85e1af295e556898d386e0500baab7315c2093842424c16b0d1ab80c2e08111282b147724b4f75b23e71104968e5e261808791bc1ebdcdd95d8cecaa196a4fdd86edd31a46642fea0813f9f49c27f9c5bb8a25b97261bb43907f28b66d1adb78f20801653ed0867189bee35e85bfbe}
\pessHexLine{d70512a6db10877c3701a44162413aea966590bad21f84c65d2b5cf7001fd8fcdf514f187411f7c0f72f5f5391729dcacf3ff6323cc0cc4749d03b262886c0d256c5778f637c8e8422c9efb310e5816f3e0fd3969769c96846b8fb9bf4102c0354b7c26855c6d7221dcb5f2aaafeca47ea436e4567d015c0a722b8855b1e034e7ad50b66d88ad856137ff2c529f5a4676605d76d36073b4a2dc179b00bf0b4ef}
\pessHexLine{5f0f33973d690b703644fb01ca0f20405cd72455a92735e7b531a878d0545f0ec27403068d2968f6619e0a8666d0fd1af333f019c2b8325ede1b02aff33006e556789370ea003eb2c6957ed8e0664f26bbb876b31921bce97ad93ff9346cd19c22b7bb7819feafa9dc3252db766c2b3223ae895dde219b5eec3d28ad299569bce41fe82d51c264ed47dd89cfefdbe86f4eefc4148e9fc357c36658f8d78b8146}
\pessHexLine{b5272d4d7c498b08e1fac95d65f290d88462fb3098cf559731f7a62e9fec573ce1b06ff56dd1de2ca21e691b2164194d39e1e7c169ff2f504b0304140000000800000021008528458f2c040000620b000043000000757073747265616d2f5175616e74756d416c672f436f6d706f6e656e74732f47617465732f436f6e74726f6c6c656450686173652f506c6163656d656e742e6c65616eb5554b73e3360cbe}
\pessHexLine{eb57a0b317abb3661e871edc663bde346d3393ddecf3b493d1d0142cb3a54885a4fce8af2f484ab2e2899ba49dfa90502000021fbf0f3c996697a6d95959ad3c4c440ee7a7e73fc0c7b6c41be40d83b95210371d587468d758b2ec132ae40e4b68758916e60d172b8473760a4a0ad40e813b28d1092b17e4253578da5f4a8570737d79f5fef315cbe6ad5f19eb66c359f005799d4d4fb2ac3665ab30cb9a7641}
\pessHexLine{f940d68db19efcb8f66d3d5715bb3464d2a8bd63bf718f8e0cda5ba314961f565458f876deb6c24ba3b32e9e5327ff778e1879dba0e5ded8171cfcc283de991215a30d63a55fd547832cb2b7a19510c33e282eb0a61cec17c92ba3b97a32ee86ef4cebd9675969ee5b8b4f067cd5d273bbbb9456b4d267d9c9f4bbec155c6db9f0d0ac764e0aae6841aeae670565966b0431a03f8dfbb031b6ccb22fe4418d4f}
\pessHexLine{efdb85f4291264a0222f61694d1d53100a95a47ec09b3f5103d74439e22b1dda92d1115985c732db482a1362468ab2fb8252728b35979ac234d15aacb8ae88baaea1d87099afa95ea1da52ea2ab49f99e5725a763852f1940fb5a0ae362b4c7d915a5ae583bbe9f8100a72d40d70f8c348edc1f9702f91f29ad7e8484638c6355edb012dc9d5684174683d5f909e1c26de648d956bf2078575cd135245c4a318}
\pessHexLine{ca9c504f1432834fc8550eb30ce837990c3c8ae7d5915b43cd13e66488fa18319ac4bcc1efb681982dcf73b6a6dc2919c0ef522dd0fadb21beeb67e0108b683b38cb99c54a3a8f36878b2e1ae01df7566ed9bee665ab61c11d5dfac59bc10b402ee148e66b9a49dbabfb56aee1ac8f84d370279a0ca8084318fd82b4146e196e1bc2a247a8b3e6f0fde0709d136417b0d851386e892f664317afda5a9321f1e5}
\pessHexLine{117c28d723907408e4e9069ed3089d963fcf33d544984241e9ed06be8d8a1ac870477b8ee44c7c543bf876007bc19b46ed5e43ccc9e24781f7855c2ee9df5dd0f514ae68e8f71a4bc23442b436ea60a03a06e9d3014111bd102130c92cd39bd0d228f11bd3093c5e1703524437fb139bc5430d1489924522f99e2ac672a1488333b88dab3826f303da27c8694a55e8c9f62b8da173f241bd96d6e8301fc9da65}
\pessHexLine{62d79ae8d95824a192c8f692998c4431f7a0e29ceca31e53097407daa5ca591dc186d191f951fda4d42f974a10485a77271fd7c0bf5280a294811734400334c13ec664b4d381f3cfa050c6155f8f383249c5cf7a00de86cf3d4ccf11c264541f8be9d24e5ce6ec8c20798050df5a578a30f402d1b3e223a39e912cc05f04e88f6485e01126870c55f626a90bd1bd877b6b545ce0265d8aef6c09a5a4e8516d77}
\pessHexLine{d158a126c228f9171ede3ac1923d3c2808eda71fdf8c61ef644cb58edb1cad8bfe4118e496947048b9ff3a935fc4c5c9a3af5ce256187d483df7bd316f393dee3f879998d0a5a152d9b9ad0e75940df7140bed66684fcc0077002e435dc63f4f3ed87f03504b030414000000080000002100565d0171000500000810000047000000757073747265616d2f5175616e74756d416c672f436f6d706f6e656e7473}
\pessHexLine{2f47617465732f436f6e74726f6c6c656450686173652f517562697452656769737465722e6c65616ed557db6e1b37107ddfaf98a240b05b58ebcb431f04b8adaabaad01277162f7c930046a77b422b04bae49ae2e29fa5aa0affd827e5bbea4c3db4a566d39718b043560432687c33367cecc508783642cdbb5e2d5dc405a64707274f235bce94abc40d6e630aa6b709b1a146a540b2cf3e42dd6c83496d089}
\pessHexLine{12158c5a56cc114ef223a879814223300d25ea42f12959710186f667bc46b8381f9fbdba3acb935167e652e9617f175c236b92c1619234b2ec6a4c92b69b923fe04d2b95213b264cd78cea2a1f4b5a12288cce7f6206352d08a3645d6379392760f9e57cad79c1ea249c6514c5a73c4fff6ba3bac27029fe4518632955c985dd7b3e928d8b3d4014e6df5bf35f04374cadc75c151d37f965cd0a6cc87dfe0367}
\pessHexLine{95147b18f9041ece2834be878ae8e082ad6567f22b5e51dc9d22251d0ebe48be8457ccf00542d15304ade50896dccc9d4225299db8aae1ae9b72335058716d48e004a7429324d764832b5698b0025cbb73b8223b2e2a60654955622b43b6a898910aa48029af06284ace049582c10a5552b329d63a87b7c8a98456f6ac14f51a8c6242d7365be49819aa99153973d616f7826820498191eede36cab47611c394}
\pessHexLine{694e4e2d4ce2a876ac3177c0c6ccb8f0700b69370d82f084cce8cfa0a24b614962c95d0d0ad6a0a6bac66d8aadc4761546a652588f9d61532a708d5ef5c4f9c021e94925dfa8289a9e5639737074d7b635a70dd13553bf1c03f389a09008d27737b86aa5c603171b2fb89990b7aee074eb6dd47689337fc66b00d2252f29b9439bfb0c863198b01b364f138034ecf4a2c9fdd5de26cb0b46615a481b397ad27d}
\pessHexLine{a0672b2c3a22d0f5b98e8419a8b58402e5d12c25944e24241e8a825b8e7464e0beee7a825cd8bb8185b280542a56d4a49321bc769f5eca12eb0c7edd8af8370a8c420b828fa21dc28fd4917d5c90f6a886b130e0fd1f7f055bda67a2a2ac0e49a98cbc0f9dc7fb154a33a2a208ccbc71fa682c0e88e8d2ed6c843b1de1853f3c320f9aec40ee41aa59ed7ea37b876ea3b5c0fa8ef81541e7efd08bbf13c59c4e}
\pessHexLine{91dc36c51a6e21535ca05a6f14aa8d8d682b0de4b6615b1dc495c0643b31938651975a7da6fca428165c4961830fc98248567e4ecd47b50a3d2d3199697a4f5711f6631970f765798872ebba0c4ec37d411eaf430bcc956f728fd6d8b9dd3dbbebf822569b5e374d704600ef6666a7e944d7bb283d3812184cd7745e2de1663bb8837f64ae576148db2d9d62d48ed670d54dcdbac51c5786d6e68c64554baaff}
\pessHexLine{38c688f2b46ff231093ff39a3a98e9e1f91691473d6d287ae96ecbcbe82c9d750252d7bf43fe4fe0fdef7ffa4f74ec9b9e0d3ea37e2dae97d21316ce1c65f0e2c5431bc79955bde88f038c5df75f51602de53e220fab197cd51b9c6740330aad8ba1c7fd782226c5e69dd137dd530bfd088e4395523e901022a43b133ed24859e8090913ed81dee045bbe9a18f0835d8959cb4a99de133fa4c70723fcf194cee}
\pessHexLine{4b21cbddd8866f2751731fc4d3466b84a2522355edca820c4817a4403fd9a30e675ce94d75ef90a9e96d5e182ccf054de43d347e3085ff058d1e3fa44751dc9b4ab03f7e373a89d51bd9a103a10ac13a8b2cd043438af27f49c3f13e1ae214789205ab34278583c0c5ed038fae7e94f9211807a27f0cda17b47dfcc5b9298ba2530a4581fa23871eda97a9feac8f92678d3187fb5ad9776eccc44dee9ec2b9e6}
\pessHexLine{d6e48d757a007bd60a219f36b8edf3e9bf3f3c3e8722931f2faf646bd6c787117ded707f9e7cc5ff0d504b0304140000000800000021008ceb42b9270700001e18000043000000757073747265616d2f5175616e74756d416c672f436f6d706f6e656e74732f47617465732f436f6e74726f6c6c656450686173652f53656d616e746963732e6c65616ebd58cd6e1b3710beef534cd18b1448eb9f430f6e5dc0}
\pessHexLine{3192d6409aa4498a1e026141ed52120b2eb921b996d507e8b9e8cbf4de47e9937486e4fe49b22cbb692fb696e40ce7f79b199e4c936b5d6d8c58ae1c8cf2319c9f9e7f053fd6057fc55995c29594e0372d186eb9b9e5459abce39233cb0ba855c10d5c552c5f71384f4f418a9c2bcb815928b8cd8d98e329a1c0e1fe42480eaf6eae5fbc7eff224dae6ab7d2c65eb477c107ceca647a9224a52e6ac993a4aae7}
\pessHexLine{c80f445969e3f01c53ae2eafe432bdd6b8a4b87236fd8e396e714139a3a5e4c5db150a96be952ce7251e4822314335fe5706f86d9da97327b47a2a8f371537cc69731cfd0fbae032c50d6d845b95e95b6ecadab18302189e3ea79b88bed339bd664a2b9133f920e14f4a386636d7c2e4b570873cb69f227dc79914bf1e27e52bb6d1b54bdf8ba562ae36fc1e829f9c90de3892df25c9c9f48be44b7871c77207}
\pessHexLine{796b60a8c8c2b030bac4d8349c87050b4c15e0d61aae5fbff96013cc0df54bbd44f1d4d2c770298a42c6c330dff8353a8edc6b263d15e83caf8de12a4776b6ae2a29f0071e4c2a869ed94c0b5e71cc1be5029b143ee825c77d036b745ccb12ddb8140a99ae985c44f126b82b2c089b70524806015851606e523e760a4e83883a86d00493309775417a08cce5a5d473641d04485ea302f59d90021d834218a433}
\pessHexLine{c455905bf098362c47ad598e2ad9a09f6db2da740e4c7df62a56728b88c0fb3ef101b615df7854ab1cfd84513a47f696876c492a236ef13c2248d4fb671ee089a9259ebb000a9a318ce6c2e1c74b14e47c8c3fa2cbe1e23201100ba0ed4b382529159c0197688f7826e577158c5a7e71750ccfda0337e34e0ec9cb9241aeb4cbdc1a010e6f6616dd70013244e473fa4411f05e803603bdce44d5cb44181dde9e}
\pessHexLine{074e97106fc01f1be46a31d2e1e341d2d98ebc3174795608b6f47e1c19be14d661a4910dc3cfb1177a54f584b880179f6a71eb11041a92f40663164d3412ea56cb3a1e7c592bef34dc0dabb7981c1dabc87c1dfc77b1c50cfefeed8fcef6c17aa351048806fc52bdf0728cde91351a06e3c12de92d2af70c7e60ce88bbb455375c8b5ef59c3df7a732bf8c2cb6af182deae834b8fc365e383466f0e8b87525bf}
\pessHexLine{7360f41add23eb52e18259c3c7c8b6ac65c6103036b3c6e75a618ef7b79b9b27b05f950c71c5787ae28bb961b94b6d8deb9f322b7cbc0fc44351c674faaf3f3d41e7dc99d778bec9728f8b16b39a1c88925f46d9e19bafbf8d9149bb918ba01c07edf12c83422c16dc501d256ee1f06b9eda4d59767b919276b7831835446cec45f0100262cc342807cdeef742ceb9718d6d9a3ced1c7c9c3f3f2ddc1666bd44}
\pessHexLine{d4457e2345fe44d4394560f19776211651afad52e9a71a91c8fa88f77905e70f0745be42aee8aa1df91e21d23866df310251181c773288481095ed0dd246d410c8930825fe8362107d8eff76c0cac37c5619ecfcf23d407f006e0705621a294fd01048771cd88eceda2ad261c5684fe121ae8d30432278e8f46977ba0b3e7852803d2ac4da085b3142662690f54218eba8da6aec75bafa192ff817f6fce2a367}
\pessHexLine{3d89bc67f798f68071a350f7dbd35fd0b7e0536d78a41577556a0c1a00f6a04132b277c0d18550114883f5093abbb5c0dc1f441c6c72ff6cd899e0f73338a3c43b8b7a78c01c120dfb9bbefbda6ceaf7387d9fec6b8d90f01eba5d49220c5091c2a964d6db6171aba1d70be29829be9c00fec990640635552704c28ad6b31b5acce8eba6efffcfa7ed596fe7188defd11635f5e2ff1fdaee04c4e33cd6eafe48}
\pessHexLine{b57b49b3bf7bdea58a249420d14013ecf57eefd367385e3456c3e05f9ad6ba556d579417aee182966a002cd7dae00c43d3325e1ceb342669f8753a894b67b35e9a6245a7f22a28adb772d1aff95c340b195ba6de15335f9969700cc0b98be5fbaac176695b23bf5e0313662912ff8dffe5c7f6f14ec9e3ea5618ad681cf7d01cc9b071c6fea5323c36a76dd73ccac340dd1c8c2d405afaaa0c3d76e3cfd61fb5}
\pessHexLine{91f11fd5e0ffae0e0f0a01d5e4f170d40a191c4ddab6dacd9b45c972a3af999459b0eece018b8d4edcf237bdafe7a5565a1469ae633a6c5160bce1e83420eabde9d01b421e466c1ae87adf18c8f1a926eb46fd5d8bb79b599812b6e68b7c583fe3a09085a6acf17d33535022fb41c55a9d87bcee3e9398cfdb93e756803d302477a3f66c3820b5cde570143ab4eb3960762727d3297c5811861008397a8fbce5}
\pessHexLine{53121382f57da6c6f78cf062d3bdc18439243cd04448086f37d393e6d1ab9dba07a68c31143dfb94f447f92f1e4cff4764ff256c8f4b31f27d8f4eb1ea3615478c76d1f603009b6c8f641d487a18bf32cbbda041103c1a76f9cd90d27a26b0e93d2841ce8c89af67cd135bc117ac966e5a92e1a8823265e9283ddcd1cb965e2b7aa9d6b5c9393834c7c049f4a4d4bfe0487f04336fe5ac7f53ecbd5f6e057510}
\pessHexLine{b0e11f1220e06746b3e5d0094dc95ce3d84c6d6ae34ff4cd5ed7e291e05b1ca6fca1c36137a44d38369bf4e7c117ba7f00504b030414000000080000002100d1dd390550070000ba19000032000000757073747265616d2f5175616e74756d416c672f436f6d706f6e656e74732f47617465732f4f70657261746f722e6c65616edd58cd6edb4610bef329c6f08572285a528226b0aba2ae1bc44613e7874c91}
\pessHexLine{c6b0a915b992d6e59f97a47f1a18488b22c8b1971e0b147d851e72cf0be41dfc249ddd2529d2fab5ebb6400fa645eeececcc37df7cbbe47a53db8ee273ce86a31474b7019d56e733789e79f43125b1095bbe0f7230014e13ca4fa8676a2fa84f49423dc8428f72d88a893ba2d0315be033978609059280471397b33e5ab110521c1f309fc2e3dded877bd64353dbcad251c4938d722db02909b4e6baa6059197}
\pessHexLine{f954d35810473c450312a659b0e50fcddd90a55a9cf57119981cdd8e3835bfc2c0cc4724a5e64b3426fcbc70433093c5c6739ce3a3908669627e43d364a6d76b5a3dcffa2c7dc659c0527642cda731e5248df88c892f53e6cbd93e3dd3b4f5e68ab60a7b24408cb122013ac414e058b88428f79468da3392f9cc801de2918070cf80edbda7b6011690d0037b6c29efb1528c033d23ae587d48fb9c00e1140282}
\pessHexLine{2378612ef1b5a87f445d8c1e171761c31021042c1bf59513977137c320dc284c529eb9d23ba7193203bde035c1a02b219e32244396e222dfb37028d9520c824fce91631e8d293a8e4220e08ea28486182375b394e1239f84c38c0ca929e9936068f854d3425c24416ed22a84a2da9a86de43d88b78407cf603f5bea522449c11852ea29ba5a48f5c2d1dad379bf084a6885f4a9a034e6989e538ccde0e74416f}
\pessHexLine{af27c758b64e03f6f7db06b40f0c10ff9bed83839e0918dd97fbf42cc6f00f20679a4707b0f334860dc82958500074c98d04da0dd8e86a7075dc8c064f48cad9190e01e82c3cb170e90e5cbefd035656f6f536babcfcf9a70646b1092a067cb2c3fc3ee5e994451aa0f7cfa52f007e0afbcab919d0c0c9d4ca8f7894c50e1b0c0c48f0de4982ccc79f7875c49ffc81f00546ee059459119901c52f654efdc141}
\pessHexLine{6e392248a291b0c610e53ffd4629940b031663a6872e948902b228050647e5fd80858e8bb290e0d3cf37bfa8dc1fc9fb043bb30447e647e2d83faf6782f9c1462598bf9d0dc0dacc7c90769dfcb12c7efb363314955209cab1105bc609b3a0c213593643e69c93415c0a3c8a098d695d2485a9f90a74d4a346d94af53ed12a7df2ea867df28cf200f487c7193b319353dc6a5a68ac02b2516a5c827d2f740d88}
\pessHexLine{e7e12e873b1b06557676125397499d48208da43885527351c29b526cb522915a0aa8c801516a5c0abc73e6947e1541f42b3b4039ac9b6718a7d81fabe3b251bb0a89bcca5938887c0f66f94153349235147a3ce45b7c08fa2c905e08b7350a0afaf8a44f7dad4a1df94452c243743c3abbbcdf5534727fbf859c65421571436a15a2286afbdd2d68a0e89056d921cd7ca3347737a1fc2956bd2d192c385e6fb0}
\pessHexLine{05ed35d6c6a96d66c0a4b4cce99dd73570db223bc4b655dd7104b8af6f09dcb1fcb436a175ab7bca7f0a26f645ca23dfc7c647292a31358a01ec3875aa6acddec4c5a16a2ecc9de5f5a9037717e8d37635ced912959e46b944cd4871b652b961945e43ac84b9d05551f15c131a93ead591ea5540b59c8029eb1b6a58e7da1ad6a3876fd8a7b7ebf72ee0e30718df7481f52a6821039c98391e3b710651c6e591}
\pessHexLine{66b73cd8e47815b283c6a0eb2f28f1cd98157bf53adcc35dbd54a606ac9574bedebceef8a6c45474dbe5bb5faa9e1c648fe8327544416f0b1cc39d8516dd3ce249bb4ecd6e7c20e178becfc31b1dc8ca88178d6a9439a8c85c85e9b80fc47e8baf23a13b8278841514ef24d8ddd0f31819ea287eb258ef2e1a3d6009e4025329999cf435da3a570508f44fef64ecbf350aa6a3dcb50b99ab97636c5aadc22221}
\pessHexLine{bc7cff3e072bd7a4fafaa525bee37af44cc058abe502e51cabe6328ab9b45a4a013c72445970e794ff6451c4af900e9ddd83696aaa8a33de982c64685122d6504d54114eeb1fda9ccadafc3ff6a8aba8da15544b959a44d7be1d7467f442d9f842198a06521a70a539721816bdeee8f39ab4b2584362b402abababb0ed636d22eeddb16148c3dc71f1ed427c1150ed8f8720495e751812d73579ed56de98d416}
\pessHexLine{6365fdf43ca698638acfdc11098714935513e731690d161b3572d5947c9d0fc7d25d9d730bd72ee9347e712bf2b7f2fc55bf59327f4be6ffbab219cf45c05a06016b6904166275030c2c81c17c20ec1c08d51ab604c2964058cb02612f0384bd3410d66d025191785be0604d03c3587080a9b1268e4ea54d4e9b43ecf56ad308d54c46d129e84a037e1547920e1e1f3a30e051007ce01b207ce001c480e4d8a8}
\pessHexLine{52d1a8f665ad44620695dfa555910ee1c18c651f54975dc3e8eacbaa2f13b86ca5f0462db17c1beb59976f7f1734f8f8670f67a88334f18e2216a6786c12df36f303cb6924befd9d50d4e137d645f55c28655cd5537ec8b24a621dc2dd5aecb9e62ae1a7c7e23b99d86092f32028e9a71e3bd1406dbbc70e9e811c9f0ed2ca114f249164ae3b3e4e5553cb33b35566f6e58f1f26a2b5c7d1aa365068dfff97a2}
\pessHexLine{add5fa4ab8e2087ecd6a60992f7a20be288b0323ba9a96af08ce1e9350ae9f8ec4363b01c4dad4e2158e303049c1fb630ab625f3d770c214f68b1f222c39b54a4ed9b51582222569e8c9cbe4e76b31f217504b03041400000008000000210089faab3721030000e908000037000000757073747265616d2f5175616e74756d416c672f436f6d706f6e656e74732f47617465732f50686173654f70657261746f}
\pessHexLine{722e6c65616ee555cd4edc3010befb2906f5b25bed8685430f509028427425a082c2a58806c799ec1a39766a3bdd5daadefa1a7d0f9e8287e893749c649740b708217aeac549e6e71bcff7d993d53edb35c5cccad1d8434774617db0fe068ecb140f901711ec280595d3814587f62ba6113b4185dc610aa54ed1c24ec1c518613d1a809202b543e00e5274c2ca84a2a4064ffe4c2a8483e1eeded1c7bd88ed94}
\pessHexLine{7e6cacdb58d48253e439ebaf32969bb454c898cc0b633d0570edcb7c478da2a1969e15654265e04fefaeb118bda38d45fbdc637446c1dccee6309c3a796ef099978a32f242e194b1d5fe0a7b057b532e3c188dfd2f65223d1463020353a0e59e1a63ec744c84819f18c839f54f8b145cdd4540d1305ab1638865a9c9dfe06840621512eea46389e55a8c2320c819708b44698a05d2a2690b5905805314a59794}
\pessHexLine{48fca1ea81a682043ea2f6a81f824dd0f758a1b8c03ce4719d82905694b479619c8fe0a8ceb0c895bce601cb41e9aafdd1ea78deea2faaa4d26473243fb6d822abd182c82a3d4f487287224005defa70889ea7dcf37e66111f700697a9e4a3ce5a0ff0f337797bf3bd7b19015569044f31ab1382601f0ae8dcdec006fcfaf1b34b8f46bf0f73a8ce7110c5c11a39b7183cf447263be4deca29b9003a2b2be754}
\pessHexLine{75b009831e34324738a512ad1aaf179e61f70236aa4480f7522568fd92ba5de824b326ca4ee0bcae17e598c765bd997d6bca22965976d184e1d48384abe62b933a16d4ae23dbdbcdedd6f755f86ea2001c9dd93bf852c5bc28d4ac078dc551a9b949187d155363f1b0b7480f65c91087ccf0a671140f2fbacbe4ba466bfaf5595c2e5da35b8fda7f443afd89705e5cc0a7e836d778edbf11f0b43d5ac2b05a2e}
\pessHexLine{9fa4794d029a1035917e0c8102ac269ca8d9ab33daa22acc73debe91f102a2c3f5886efe069cd028e9365c77da97771ef018fd5b4d8b0d0f77e859a9218cdcad6d9059fd068330a534ac012a870b6eee1f8a79d1c67aff6c84730695e041456b26d4b92a73cdda4206f37d29eba0ca6833b584f4472e8de0d6ca703c16642f867f98e82113e6a3ffefbc37d7e9e9eccfefdf3fd2e039e457aad577fd0534a01f}
\pessHexLine{63b5b47f4abf01504b0304140000000800000021003427fd71ad030000f10a00003d000000757073747265616d2f5175616e74756d416c672f436f6d706f6e656e74732f47617465732f53696e676c6551756269742f456e74726965732e6c65616eb555db6edb46107de7574cd117b28dd6961ef2a0d60154432d0cb8b934e95311082b72442db0dc6576979295a26ff985fe60bfa4b3175e1c077650bb7a10}
\pessHexLine{c8d99d3367ce5c7836cb2e757b32a2de3bc8cb0216e78be7f0a6abf01a79cb60252584430b062d9a03562cfb0d25728b1574aa4203ab96977b84053b07294a5416815ba8d096466ce99650e0e87c2724c2f5d5e5fae5db35cb569ddb6b6397432c7887bcc9666759d6e8aa9398656db7253c104dab8da37b5cb9ae59c99a5d6a322954ceb25fb8434b06659de94a27b4cad27d4ecc9fd6e7575da16474a08d70}
\pessHexLine{fbe63e7e06d94fa4507063af252fb12118f61a4dd3397e6fc827777df0fa353fe9ceb1b7a256dc75061f74f85d09c7cde95298b2132ecbce66df64dfc2fa86970e28a0116841ef8003e18903026938fbd06d8503dda2893964efa8256cd7b652508b44bb364010e41b1bc6529b958e4e2b417958f29ab9a3067bb20e1b06eb039a1368ba69b268a3166db85096fab2dc735563f50c8e542a507ac4008a222801}
\pessHexLine{c1a5f818b8f8ce26d2a11358e840c51bb4d4d538cddfab4a475a95d416548aadf41463ff9004b344e84ece5e9113c570819a4f0c8352437a63f2aa825d47aafb0832d61d884f6a34b2341cac50b5c4371e7ae5360d27e6379b18e3cf5277cac1125e72f717e4bcd90a0cef298b586808b78a0ce8976bc34b49e55ac2abf0147abc207bcf6909a9daaf7a4b1e625b981709834e6bf4617ea6498fe090c7dc9703}
\pessHexLine{0b761406215e2dd8588d0b582418a38fe42dbb46915bef45fd262cc1a13a08a35513f349acd99572685a2fadaf4201cb8894dfd2a8c7eabd46bd13f140b560514a98442a60c2e92260c3e09d5e291ca5cd4a6efdfed4aa362b5343beeb1455ea2312d97f3efdfd3d5cbc803cbd53718a22058d5927558a27824c847b54f86ec02564b1fb4c1f3f81659c8341a82f0bb4f5b5587fe8c4c1eb52b0c5a049c27e3c}
\pessHexLine{6ea44ed0b780c14f8d8239a0a46fcb39d5f902b627ba2209844f0291fdbf5020a43d3f4c164e1e28dd6dc365a295e669d8982cc0d82bfa1cdec444e6d4f863f8698ae1b160f389788faa76a49a8a3d2893322ab5369550fe831766f1ab29f9f01b1ff47fe116f0f1c6d12226c57a93501b8a444ca7564ff91458d0fd64333b199ecc11fe9864f83e186b545462e9e93c2177a22e62f891a65f703ffef022d189}
\pessHexLine{5f9c693bb2a1d9a66b043659643ebd3979def45e71a9bf1fa16f6d9efc313d18c6775e3c1ea89fd7f9b865c286b92f2ead8d07f1169f4ffc28db30a404f66c1cd9e8e9d5f2e5c85055e1efce07fc5f504b030414000000080000002100638890bdc30700005f1800002e000000757073747265616d2f5175616e74756d416c672f436f6d706f6e656e74732f47617465732f537761702e6c65616e9d58cd6e23}
\pessHexLine{3712bef753d424971656a2c70eb007ef3a58c77182012633decc047b308c06d54d4944ba9b6d365b3ffb0479a3bdefa3ec936c5591fd23b965c901069e16c92a567d55f5b1c88b597467aa9dd5cb9583389dc0d5fbabbfc23f9b4c7d54b212709be7c0933558552bbb5699887e55b992b5caa0293365e1b692e94ac195780fb94e55592b903564aa4ead9ee32a5d82c3f985ce157cfc7077ffe9cbbd886e1bb7}
\pessHexLine{32b6beeef682af4a16d1ec228a0a9335b98aa2aa99a33ed04565acc375b2744d719b2fc59dc1a15295ae163f4ba76a1c286b679bd469534661bd44cbcf963977ab5f4ca6728113c66ab72ac483b245e3e4291d56891f103056211e7299aa02558a3b599a52a7323f6af349c1b76f3a34f98ddbbe45f4a3dc99c6893027ee0bcc844c97cb7305bfe865295d63d51181df9ccec54fba7c301bf1832ea5dda1b4ae}
\pessHexLine{cf01e4b7523b5c7fa76dda68277e5532d7ff3ecfab7dd128ba98bd8bbe85fbad4c1d7cf9d7ed032cac2930dbadc21a485d2373402ff45ac1dda7cf5f4156151ac75bd551f4158b02b52d9503b54d57b25caa9a2bc56d0ca49878016b99cfe6e41b8e198b1852fa625165aa52f8a774f90ecc222241343fe750b19c00da21530bd9e46e5650eaa28a3eeba1a951111bd696a8b11b69b3693497e9eff405b2ccda}
\pessHexLine{51c8b4552c580bf8808450c8d41a5c511abf1f328493ba241fd058b402d7476a5bc9b2a65952859b5885fad0545410a0516baa2f9eafd5734382885beb5ebaa34fb712cc0da52c548d7ca386f1e134fdb29115ce9b32203747b6a9bdbd14a7198341c856ab5d4db503cfcd9cac40d3362b9dae1881dcd0cc1e4ab6218771f37f3ca233a65653c659a7da2556654daa71aba736f1106ec83985e1bab5d1a7345c}
\pessHexLine{c1f50dc461accb6f11ccb89a88b42debbee4bcaade8141d8c999190b77e903555fa1d39e77b748c273bd9ca19c96257032ed79b467fd4007ba70ffdce835577e704b709da12b11407ccc9b0f68e19645c92f67310520f6aa6a8c135ce27018473500e7e9a977453188e561e9cc8d5bc15ae68daaa7b0417e26d0d15f59d74d51b13ff84f694a42040793844108ae63e11412c8ba64804052496d21ced5c2f973}
\pessHexLine{102141d6416be09a2d1fa2f5ee91d64dfdc227b8c101fe9c028d3f51f8e73b945ae8324925151febfdfbdfbe1f0cb1042e420e4a9646e61ea04553aaade3f06ffd4027c063acc42ef217f0200b117150dd3153cc772d6248c61ddbbce097e3e961d063e98c4520021b7e6e47428258b5d4b5438cd1df8325c22c389506a8e1396ff51af704399f5bb5868e7bae6170e4f6cc09ddf1cb75ef79ad2d39caca1409}
\pessHexLine{69b83ecc5dc27b88e7c426a9ced484d0f288b5fb9377ede60fe717412b2272bd7043b97d3bc9aa8731b77de2b55a4e26dc98852389c70afe0221ffc2449b80740eed108c239627ea39d18bc5eb0e4002c944149525c45bbe34f4ebbfff81955c13fbe6c8bfc83df142dbda111b9b323bf487cbbfb38413d117fcbb47169b06b9a789b864cffccf29f06cefd368958cd789771fad10b4baad1c5acd764bcffba8}
\pessHexLine{f855007ca47c8c086d566037f028b32cc143a818cc3d8174412f2f53dc31c4317ab2b4b7767902eab883b2cf8b963f83da219bc240201e26c224fce79994231520c332d79d758c426ad6c819a8c0e3d6472d00f9bf3ffee8535fb5ed9df01b07fcfac08c44c1d7e1008e9f90ec9450b92e1019dcad564e14aa202cab1c33ad3352549658c8ed2678650966767378004c2687d5e53b8d3d62df18a2187ffabc8a}
\pessHexLine{7e8079a4eef6317f3d8437fbe76ac086913e55f12754bfaca2bdd479ddac7de6984ce0a653f7ead9d6079732fe749d4cf7096e7a8e634170f4487e3a38048f1da483eaf655efa91c531e4774e96c38fba22eebfb16fb3a1c8b443afe2b7edfc5661a26e3cb6e6888cad9e7b50770b02d7916bab9d361ff13210fc89fe912650424515ba29caa48fcbecdb8dfaab4c11ae32eb3c13b53b8295cb4565db45707be}
\pessHexLine{6470c5496ab855781da8b8ffe77bc4b015a38338f5572c888d9569ced1f8cc5fdc0f4cfaee23dcc546bb825676d81de4d814b566fd6925702028c255261eed58fac67e74038ed0247aa19371b9a3bbe8375403dff888c7c17864da6788c7cd68f1c73382560589c9a0391cde502938f4bc43d7601fcce12d83afb55dd3476d759b0b2bba118f77d0217a49219dd5dba3418c55b9d6d69474d5c1b9b04a7c28b1}
\pessHexLine{7bace836c92cdbb274dce6445887dd87573fd042e9da77a8a11c6bbcaf61d661f53f0615d3a35807935f2c401cdba9e3f1ef84c7d36089a383df499716496bb2d7fdb27ebb05896fa0a77bada038983d71149d56ffb40fda78139f144dfed43143d7c91ce9f88f9cc07d4a86d4b5fd6b0c7ea7b8a4e6b78290abfe5633cb911f1bb97cf9e2b14f2243654789642c9cfca23378183a871862e47ce4c69befbb04}
\pessHexLine{9cc086ee5d44e8217331230f9218277dd260d34dd363e5d32ef5a48bfdcecebf9980f6646a16fe227758d460d2b4b178f14bf9d8c148115ff33dd866ca9ea8ddf02cf33a6e2f6b92c5be5a7aa2b98147ce79cf705338f6231c9c07f757f6c67353bd9256f50f371b6d957f2fc2ac4384e6fe10a2f58307a406433ae3a723c0db68559f709796277ef9db5d967983de64f7e4fb8f5e47970d97c449df8db9383c}
\pessHexLine{049966076f6932a5b657961acde00aa357be329cb3fca89661d74b2574928291d9b0876e4af766c73c2bb2a83f82d093cb8e56d9173c25f8cff87bdcff01504b030414000000080000002100d7ca7bf85a050000b01400003a000000757073747265616d2f5175616e74756d416c672f436f6d706f6e656e74732f47617465732f537761702f436f6f7264696e617465732e6c65616ec558cd6e1b3710beef53}
\pessHexLine{4cd18bb6b0e9d4871e0438806ca84500237162073904ae40ed52128b5d724d72250b45af017a2dfa007d8bdefb287e920e7f7645fdd8d6da6e13c081b4e4cc7c33f3cdcfeae8303993d552f1e9cc402f4be1f8d5f10ff0beced939a315814151803bd4a098666ace72927c6005a39ae5508b9c291854349b313826afa0e019139a01d590339d293ec65b5c80c1f3092f189cbf391bbebd1c9264509b9954badf}
\pessHexLine{da822b46cbe4f028494a99d7054b92aa1ea33ee0652595c17b5498ba1c14537226f19160c268f213354c93cb05623da7635624e13645dcff81c4bb8a296aa47a5ce87d3de6e642f1921b3e671d044fb9a06ae9a00d4526732ea60f454231728ab97020c947c10d0a930ba6cada50c3a5b8d7e0b305cfa4304a162bd7f640794e97b236e4924f0535b5628f1ad953e0a3e105f9918b0bb908014469ae93e4e8f0}
\pessHexLine{9be45b788714c6a705d03c471a5bea5e7e1a5c58664a8514c6ef63270599c407f811339e2457c85ad9887261d894a9c3c26606aa55a080dd66332aa64c3b9a9b85048d059219d41aab9313775ecd969a67a8706c1102153954a1b434b039431012efa94896b8b210b4641a4b8d458ee3538924292bc432c6f2d268d6e62ea9149fa32414ac2c29304b24968f9092f0eb82e766067d784bcd6fd0f328fa80c103}
\pessHexLine{7f72f7e50ff7ed384d00fff53816f96d7c2385be3f0938dae4901b4b7afdc60a0c6f6a3e0f1a9d8d94cc69413010e6941b278f1a3e71c5063e2704459d243883ee3a9c60d710570be9b505b0fe1cfa27305ea2221f7ce84579475dd3a1c839157bc0780e085430a37386bd11136769d5df479dfb4250c67d6ffc00d0486e90a258c2e75d4a0e6c0aacc80845af9d842cd994e227b580cf0d067bc26e6966e0fe}
\pessHexLine{8838264451f190366993b37b69e3abc093a2770c3f07663c4699b540eecb9f94e86559823719927f1218e41ec6297d3cfe4dbc5de2b87041b30ff78743abaa588e2ca891fbe851b461efc5e5d60b713b09c23e404f713d6d9cb08f885154e8a68c3229a66aa0a6d09bd402d0c99a6de7064e5e87fbe0af740a5bda842ab54df5106c6fac85afbd7ca339d26ca32fbab8609c9afed8f6c0a83f12c026174688a7}
\pessHexLine{dfcdc4d8a1eb46e128bab9c54536317e4959a39c8f74ceb5e122b347eededdef7ff9bbe9c3bdef05fa9ecf5493a3d81b882077eca281056d014028e09ebb4a349a88b56ff44a4fd7a80a0917bfd8993167a18b44356f1bc97839ca700ee39c32e7566bbf31ef8ce0857ffe065d8f75b0e44059356bb9737822504d4e0ee2c174002b0f7c5939b96b6f23c2f12164ba01e2743ac33bb0ec40e3313c018ebb7ddd}
\pessHexLine{58dad22b2723c1b662df6a6f22181c5837d62673cba8d31a74af6bb8f68538742b43498de2b7a8d3d8fdc16f1aedea82abdd94211ebfa068dc2342a75a15555bacf79661b3e6c59538f2f65eaa1e955c20a4a22ec57d45e90b306cab0d229ca43ed4cf2acc46db2e66a410415b551e9ff8861b98f8dadd7ab010b109376a301502be0756e0f479b5b9ccec81a9db0a86c8d26e121ea6053c8a96ac5e6f33f872}
\pessHexLine{625f1aacdeb5179e4cc89d459612bb3afbb1d60f91dc501974e966a780efda8877311ed57963dc998d10c4aabb29dfd3b3bdfcfb7f3369fbd66e4f47655d1cc013ce5c17b88e588285f1ec7167fd6c6bad9babebb5d538eef6bd30deec9efe75a6b8752b8d7a48b7fe817d220952ecd6acc3595b9176f0b3618e8b03ce8b6cc6c51403f1553375f7e5cf36144fefa5ab5728dc84b55175667f8f08839adb9f29}
\pessHexLine{dcd40b96c2961ea8b0bd4eaf2dd4dd16756b254d37b475def7c3e8f7cb5aa8de7bbdf1b7ba1958dbfa56216922b2110c6bcc3f7b09477ce36d5f96f864e482bd62a49a14f62f4998c8dd7ff1ef1dff02504b0304140000000800000021005c23d0a7b2030000ec0f000034000000757073747265616d2f5175616e74756d416c672f436f6d706f6e656e74732f47617465732f537761702f4c6162656c2e6c65}
\pessHexLine{616eed57cb6ee33614ddf32b6ed18d55c4ca208b2e3c4d512748db01526766927616416ad0d2554c94225592cac42dfa01fd8b7e5bbfa497a464c99ef8354d812ec60bc326cf39f7752850c74376aeab8511f77307832c819317275fc29b3ac74be4550a6329216c5a3068d13c609eb2b728915bcca156391a18573c9b239ca42f408a0c9545e01672b49911334209058ef60b21112e5f9d5f4cae2f5236aedd}
\pessHexLine{5c1b3b5ac6821be4251b1e3356eabc96c85855cf480f445969e308c795abcbb1bc4fcf352d2954cea6df718736bd7e4fb95e5568b8d38635044ea93f23e94d3d13eeb511a570e2010f209e09c5cde292cf505ea84ce742dd6f24194ccfa8b321c3f447251c31193b1e7ec63e872b9a034949e0794eb3f0fdbf7e377e0dd22b03cf9cd08ab11beab46e916e6e1087e793ab1bd04dbe808fd99cab7bb461289d16}
\pessHexLine{556781ab1caa66d096e1039a0568c219bf9d82179f712b6c130ee897200f54485fca812e481eb3daf119cd3a1326ab8503bb508e3f32af4dd2ba3619ed696da813611061e88a9768c948d86b08ad6aea58593582169b228f874338f3790cfbc5fbf0bea6dad6abb5af362c058ad7782bc7027e2d9cb7421810fcae600413eefe8081c4c245efd3d2b764629530a0cf20c68c6b8313f8993692d5bf303a25e83b}
\pessHexLine{61701c43a799d2ee073279271ab59ec2c4981e19301b50bdf4424249c2d837b7969c75c72496255f296c1ae0fb543757482b61fbef3fff8a906453d191b2d2c10ff24a1fb84c69ceee4cb405ad9544de7a45067a0cdc8087d3061924fa0a1b9831cd401d9dc26c41f45a155ae6abe37da291849c2da6199d3a0b735fe1be21bb64bf7af97548b7d33107e8f4526f8500fc1ce1762e8f48eb08d678d3428a8a04}
\pessHexLine{a7166571b4ece926942ea634d3c10453bb284ba00127775bbd12a7f77f374baf6f87baa51bdd27b3ec36cbbe24c26ef755843ded2b92dbcf5bf3b0320a04bf1e3a4bcbad3ddbf588dff6c47e663fd28f8f73e392f8c98ccf67c68e14aa3d9c168beb19bab932acf8babd054e7955c9c54f984d7fc1fffac9d9c6ec9bd577266d73e87c3ad1a6e452fc86392d1325f5d90dde7aa385ebacf5779536e4f742ced0}
\pessHexLine{b88884c112902c0dbd9fde8e13d554e33f9b23b627215e5563f983c1da157c79a51d8413b1de8f04bee83ab183da5db93c35386085bf5b613df8bf1d472ff4c636d164604a40f31e6e9b9785d61c6959cba529a3f9b721ee3ee8f5a1f5c672bb5a3faae36b227bc8ec48e3c0b62749d2f7e73a71d5a2db0ecc722c1bd28f8df70f8b389be782f9399a4232462f64e1abff36f50f504b03041400000008000000}
\pessHexLine{2100f6dfa945000200000104000037000000757073747265616d2f5175616e74756d416c672f436f6d706f6e656e74732f47617465732f537761702f4f70657261746f722e6c65616ead52cd6ed34010beef530ce2124b6453e5c0211207131554a9242d09e2bc598fed95f6c7dd9d6d89100fc05bf06c3c0963c7093e7068252ccb9267e69bf9e6fb663117ebd01da3695a82992e6079b57c0bf7b9c25b549d}
\pessHexLine{84d25a18920922268c8f5849f1192daa8415645f6184b253ba4558ca2bb046a34f082a4185494773e02ae381385f1b8b707bb3bedeecaea52833b521a6d56516ec5139315f08e142952d0ad1e503f703e3ba1089eb94a7ec4adbc875e090474f49dee783a1bb689c21f38872db615414a218418ae9ff1f6044f99e77961f15a1fce20da9781462317f255ec39615325e595055c52af5caecbe967710ce4dc59e}
\pessHexLine{f7674483c43292323e0d92843390da883881af37dbfd059e208c0a666bc5434f9cbb3426114609376c4d42c7548d4e60f865533ae48f270835287f04fc863a933ab0015ef5fb026b8c5684d8bb1a72d4083a845831195e6f70c12b87899dc5890e1c0d5eb38863b3849a4cf0bd0e7328a1419f8d9feef16422573da9ee0ddf430f0c7df44c97453e325d0ac376396565c53f9560211c8fec672509cc6e3c8d0a}
\pessHexLine{6b78a869c703ce06c2770f2bd828fa01338b359dae97431ff80c7d01b39609ae6048fdfef9eb942e6025809fd1d74bafd97025a9c7adde71c5a76ca5cb76a89d4d7f602cfd7b50e1d2436a1f08265c9841513c1376420c6086c97474ae18c12f9e28f82886cfd4d13f504b0304140000000800000021001f90bf2ba7040000810d000037000000757073747265616d2f5175616e74756d416c672f436f6d706f}
\pessHexLine{6e656e74732f47617465732f537761702f506879736963616c2e6c65616ec556cb6e5b3710dddfaf98a08b4a8045a70e90855207505da508e0da49eca20bc310286a24b1e1256f485e3d50745ba07fd1757fa0fb7e4abea443f2bea4da110418e846d0e50ce771ce3c783ac82e4cb1b572b1f4d0137d387b7ef612de9733bc445e3018290551e8c0a243bbc219cb3ea042ee7006a59ea18551c1c512e18c3d07}
\pessHexLine{25056a87c01dccd0092ba7a425357892cfa542b87c7b31beba19b36c54faa5b16ed8f8825be4793638cdb2dccc4a8559569453b207322f8cf5a4c7b52ff3915ab00b43471ab577ec07eed1b19b352fb24a8f53c40775bf60da22fb8e92633f69e9b9dd5e482b4ae9d93bc505e664878db5b712dda3fe0e1938f2e241f54bbe35a5673772a1b92f2d01773a78967d05b784b9a0ec157a0412c915c2cdcfa37760}
\pessHexLine{3438625078e286e7534931c1a7722abdcbb24b9c932b3d4ba403b70833e9bcd4c243b1dc3a29b882c238e9a5d10ecc9cc49494a32ff06bc382d7acf1ea9716717071757d0b6b63a9124215292378704d3561f115e00aed164cf86aa2715be731878f8805e14cb567281ca9c975eb2d04e93c5962706576f2f3e623eae04b1253544b22d46c282ccd737454acd8053254452a8a4c1b1d422f3d9f52a93a42881c}
\pessHexLine{65d98a5b194f7e15a6a4e88670c5fd6fd0aba31dd6e6121310b5faedb59e0aa0264087f086da216940af81760851e7f31f7f26bdfddbef033da455fb646b49cc04499fb5909cc359f762b4f4f0cde464ff6a5658b92238a877e71d9253cc67f0f9f7bfdae8611de8cb80d07e536a189ec3b3bb10cf49b27d4f12a97ff93a08a65bfa80c40674b070444794cca59e082a6597a4dfbe7add394abae1cc51274ca8}
\pessHexLine{0db28c30533436a085a693abd44d1e0af39cb735e3a02769626dea8cfa308cfe7b2ab55084266aec401375600fc15e8b4f27a586d064a56ba606a2cd2cead0c93f7f036e385d6ad2616e9be75d499b5e12518b0f204e94385a83a502e987784917522370bb401ffa3d28517b52f77d2ad185ee6b9a3964e318507f544331921f4ccfae0bb4dc1b4b785533a939a9b1b0b8a094a9758701a6bd91672aed11a596}
\pessHexLine{5aa36e992fa3d74fac7478abef3d04f54345d087da7782ea439930201b81bc6a5ae0a6e0d530f151dcc2a376e76013ee3e5022a54a19f68ce542616897ebf8ef4733435597d82e32b4561734d2fc328fd3270f9a50df6fc6ca0388465efe0f387b55a27594fd846bd8317525a96d553661adaab8ea78888950f55c92d748405b9d2449b35f6a1ab95d6053db3a9ac99306df49ce69ed6e1e85b9877a25add179}
\pessHexLine{848e32aef4d85b4de559841842304dcbf75ae68e45a3c1805531755cf79b71b1d742473ba9e7855dc35d13ebc9230551a173b2035a751846b19dabcecc8818d5ac847745dcd340cc943410aae6304294d6a216715205f2a46df7306d73b40739237ee9e175a0359e8489e8e9d68681581370c716610730a10de1f6d8c7fd9140b78ef6c04eb9deb77d11d61b3d22681babfd8e58c6f771e19715f24d2b343d3a}
\pessHexLine{1086c0171d48d28a3a847849514f92e9630612e1c755199e65e390c6f7c9c09ca6e604ce5fc337fd7a073e0157f4d678d1802e965c2f10a2c3f1a6b02cc63ea668feebfee90a25e55717ca8be3c88f974353a559b653041df82b8f59467b39fe3cfce8fc17504b030414000000080000002100c79fbc7d24080000881c00003c000000757073747265616d2f5175616e74756d416c672f436f6d706f6e656e74}
\pessHexLine{732f47617465732f537761702f517562697452656769737465722e6c65616ed559cd6ee3c811bef3296a900b19c81c8f0f3938f1261ec31b0c307f193bc8c130841659921a209b727753b67691eb62725d2c720ab0b925798124e7bc49fc24a9fe1529511ecb3309100336aceeeae257555f555751cf0f92b366b1927c36d79016191c1d1efd0c7ed396f81ad92287d3aa02bba940a242b9c4324f3e60854c61}
\pessHexLine{09ad2851c2e982157384a3fc102a5ea050084c4189aa907c42525c80a6fd29af105ebf3a3b7f7b719e27a7ad9e37521dc767c125b23a39789e247553b61526c9a29d903ee0f5a2919ae498d06d7d5acdf2b38696040aadf25f338d2abfb825acefe72bc50b5625fe0023e8ff9543fb023b6b1a59726116f6c2f6987312f397148afcb7826b2657675c162dd7f9fb8a155893c2fc5c68c91fa1e0355b35adcefd}
\pessHexLine{5e7e41212e346fc4630f5ef019216d25c5edf9c1b3e427f09669be44b8f8dde97bb8e57a6e39d01097c8a20a6eda09d70712675c69a210619fa14e924b9261856e4942cf25e2c1d9db7797704b7e803971aaa782952551d2d0d03ea36664e81d34027089729544dd4a93077378d91006bc2be64ccc2c29172d919a89d29a469b246a51d1a244a23629278d85368c37b414ac464554c7ae1f4cb81c2912d18882}
\pessHexLine{e2d86a3621a22bef3ef2c6015c7671933128094104d84c61e169e811e4400ffcd515de2d1a85234334e21bd7633ad6169cd45f070e963875675c1820bde525d9796cdc9fc17180ea77fde6490290fa9d18b7dc1b6f65b2bc60648f81b4a652659524c992496e6dfcb6f3b0df435ae154bb62414b5f53d63b5590966427178559b632f77ff8b393cb28c9255f920f69a3ae1979cdd00ecbf1827109e98429aeba}
\pessHexLine{cae0febbefeda723328eac00d8207e50f0ca84172aef94ae870228722d371152d0c11d9066563718e864bab262435a068e829c56e6370387fec4ab027876e556cca191dfb567af2924305991e0b41578a7899c25de998f5c8c0b4a32e556e0173fff0ad86251ad8c0f72236956e8619b7ea46428e65cccc6c5ba86402a9b5b289aaaadc5c33e4d09867fe209a9a753e9f94dcb97b922a2776db63259062741ed}
\pessHexLine{fd773f24c15873ce8a8dac0a73ec9a249f5d7959e706ffc1fbe1fee35fa2bb06fc9d879c3405b3b2ac7c69dc18cfd029b244a1ce5b41786b82fb89406716dcc9fffca9210e3ef073b6442bf906eb09d58490291f3fc29eaa5d7a433856633da65379bd9070ffe35f0f47dd0da313c623c3a0fb1fff16605885118753ffc581bc781848415ab56c0bdd48faf4af7f10d5b46c40510db64afbfb56c2629f72a9b4}
\pessHexLine{f12a09cce4d7c46373c4e2f3e1b262549d1baafc5b72d6042fa8a8ecd27542c976b566ffd8a6dfd871776bd9b398698fc33dc6ebdbc86dbbd4cf6fbf4ab6e01ddd824ec9e6624727ad0d28b50632fdda84e4d8ede44bba5a4cd5b57122aba7c1e093af924d0e9b78988baca250f9e30bd92c50ea15954d732a57abba86fb3ffeb3c3d8acfff40ffe1ae83fde5f0e5feef91daaf60050c6b6d5000f221c2fecba}
\pessHexLine{015b02d6486335db94760148adca5339dbac8c9e04cd742cd0fd0d61f0fec8328b3cd79209e5313a764b476fca8b7081512e60cdb8a022ee326280409395674f3fda6440e43be956ed44f519226f7750faba67e8da751e13a487fee238ca82f60e865ecc094437990671ec40e2b228caec04f3a20f665d04a8742b5e6284628ad7de15fadf7fff53accee127debd9b3c951d2117cada92b2b3dc4c3485d384b8}
\pessHexLine{6aa8ad7a65908d4ccdc31b6a7729c6e6695bb5725bcfba66acf574b6639df09cb0da2ded86855cd006a476e551a4a531853b2bbcc30351774676776a6c86db2787ed9ecfefb068a9b5317dba9d0ac04c05cab4fa662088845807943aeadea8105a6ddb576f76cebe7584b491aca8d0f49befec7f6f9a12abe13e93e6e21969d7f3da0e00b59184707ea851b47761e10e9fea7d7bc9a07a3d4d4c5b7286702396}
\pessHexLine{1d8f24b28a7f836e466a451873fa43128d12a2a8dad244cff9793137335cc72dbe0f3731eb7a67ecc7ab5d4e4a512cb96c84698eacc7bc5cfe4a90df17126908a3d0c40e33edb97ec874af20cbfd933b0fc862bfe6a3f28e6e0746ad00756a2ee3774d37365b2c2d436fd7e37c7a33d566980bfa76f535ae2a141553eee581a37bd7a49173618cb8f79fa1b92b2217ed44af16689a78731c29ad11de5821dbd8}
\pessHexLine{9b1bd236ec3b3af5f4e1469efaf65f8e9378c16d4c498db7eff4b347a4cf1a90020ce80c2627305efb23dd897b4c3490ab07d03b749fe8503f07bd7dc0800599bfdeadfb0d2d7a33eda83fe25ec7d6dfd4f2736b13d16b93d6cdf43dcadadb9c7e3022cef23c54360787e4ebd6659a1fc05ca31a47b1eb07c7af1e984bfb4a86f8156d7c82c698a87cfac48990ca99801780954238ec5cc8b1efb07dddf1d3b4}
\pessHexLine{f74687785b1c3fc68f9f807ddc99286d25e8a8f42f3782daccfd2b7d87e8d813071dc721ae718c37b647b35bd73bf6820d76065973aad7d66d2c3fcd7cd3cd3fd601a694d906c354251bae744f9f74ba66ab28db36df65e90edfb8cdbd9d13aa506cf8ed8b119a075ac338f736c0be22714b3f753587a8beff4b84ffb3d716bdacccb28e4ae8568f7e2d74de3cbf898b5bf76df77555a8f04325b8536cfdfd6d}
\pessHexLine{291cde7a993231f806ec6165c9765579f29b3037d6ad7bfee1b1ae0bd434fb31ebb7723e1eefae4655fd65a3857a72eab4ebb6ba4efa635aec96bf44c95ccf027ea6df48f38e6db2ef8530f464bb8adca6c1cecddb16aff37e0464eef81b944d04b95d1f86d5bae3e6a873596cb3e33b7a1e52c855458905b1ca35db6e24f1df5af896dc7e6dd114452b258a02d5633a6c5c9a2f803e3186ecd1375b7d97d27c}
\pessHexLine{6111eac4553e33ef88f3423414d75d1f7cf1de686003bca74e2e284afb67f8db93ff00504b0304140000000800000021003ebcd16b10070000e61a000028000000757073747265616d2f5175616e74756d416c672f436f6d706f6e656e74732f4b6574732e6c65616ee5584b6fdb4610bef3574cd143a958a4451f7a7063b7ae9122019c208983e61038d48a1c4a6c2852de25fd6a0aa44151243df5d2162850}
\pessHexLine{a028fa07e25bd15b7f80f31ff44b3afb2045ea61cb415e687590b43b3bcffd666677571d6b3b1b1df3b83fc8c10e5ab0d659fb18ee1421ee201bb9b09524a08802380ae40718bad65d4c90090ca14843e4b03562c10061cded401207980a0426204411f0b847abe21472a2477182b07363fbdaaddd6baeb555e4838c8bf54a17dc4336b49c55cb1a666191a065c5c351c6735ac0d2bc186e257df7461ae7d6a8}
\pessHexLine{e8911a98a56e671cddcfc93077376739bab7323e64497c8261298a9137af87e126e3fd38658965ad3a1f581fc22d36244fb3149dfda217e7f008736159f7c86d91b33464bc4e0cb2e1a8208d7146121c203a5c67211bd22aa7c7442c147b5b46719b9612639a0b2761c7c8ad389502031490452aac7d4c91533c2a46e8d62c9eb8f4250679c65d5ad05db7aceee3ce66b70dddc79efe59d9840db069125680e6}
\pessHexLine{5aab629fdc5f231a5947ab9d8aee34e8ae65edc429322e9dea5144a4530218a7fd26d51413962b33393b84eef538e921cfb5295d501e29f769450a0191e228a6e893e343cc29243973228e08dd693fba70c0924246816221d9634e68a4d8a6b4100624a0872472c4338558092b418c649c65a5b45782308bb5adadcf4eeb221a69d17bd6230c5782561d074c2035c0b9c86bdb5ced880ba4ffb3077834ca04ee}
\pessHexLine{81017088912476607d4623d877a404015e0bd637d4a6764a755ea98eccc8d2f0d2fabce5f4791649109406157f82c3215316fb6c344a8ec18e29fd8f48dc1794e16bc469017d6ce35363af6b0a5aa0d936d46a80382a27a0a371e0012654433ad294de312dc32316a8942a15df95a489c91d2dc144c8d6d06c3d74a4abe3ef9e9a78d1f2fd22ceb342289048ff155a41042c617c71d0e2f4609744ae696952b5}
\pessHexLine{7d1759e26a3d7ab635fef6ef7ffeaa62663562560af08745e20b4c22e2a9845e99fc25c10d715500f8213c2857b561fcfd8f2025d18c1ec82291e0919b45d22ea9a5ad82abac2c75faca5cbb77acbcf7d36248aaec8ed2f75b0bc6cfffa498ed115f499e3833e585d8afdbff102e305cecb76723b0b750ba5c61bcd30aec1323da00ac1639224dc2d79a35e30a9c54a6d0260717f2cbb13d676b5a5a0cb5c2b4}
\pessHexLine{af84f8e5e2397e37b6abe671c9b7c8482d7d3e84a8e873bf064439ae0367429a0b99927dfcf449bb828b9a24804f66a8a07ce56b14cd6c9082453d159efc5c8ee82f3493e25cfc9692267ad50c27f61a6ed55c16f9547b53ecd7a4973312add3e049d13f419ed5f1397efebb2a2596daf96ac5d5c7d3696328ee70c4893a3144ebd4c48f14b59e442dab1e1fb17f4e8874a6accd86a6115a952cfe283b6c97ea}
\pessHexLine{97cc5c55fd646507ea791cbab22adb323fbd56571e2518e4879993232d10c55095bb9ae5b8ef13d9976401f6cb67e756709d88e4d3cb677aefc7cf7eb5d5103aa5a72b9a0e9e9968355cbe5604491c224b7765cb758d09324708837d4eeda72cfbe4864bf6fad4dd0fa4896047525254a4109bde63bc848d4da3332e75964d73d1f14645a1d91f6f27d4202e6a91645d1699d3816a7a13b83df9c33436fbe24e}
\pessHexLine{b8a2baa577de9a564b2b5091939f0a30f51ddb33c4013b401874cc06193be6d8b6bc850d0658c65ecab639f5487f64418107526b5b9d45da703bde19b9421649d5dbcd040bc372ac68e42bfd34bdf4dead97de9bf6526ef480240c3cdde5e566cbd63e53694a865a49d2a85f78689f45fdcd387d7bb077de7bd83bef06f6a2e8bd4dd83baf087be78dba59c7bd8634f62f9f01d56d45d6733fc8b0763d31257e}
\pessHexLine{7160aabbc9bce0bea6baaed3894749cd56958553c69699f9e6ac752e67eddcf36919e8f266d8ecccc45eb5d6785e9a4471ea074ca0245ffd64d36aa049b22940bd62399d3ac856715e68ab525f855e191ca91f7341adcc57f754e772de28a1cbb8b3284beaa7b60998e9c46306fa44e6cdde9e25b13c69f9598ad3924aa469516ab45096a23685c99e733fe38fe4b39e7afd811c450e41cc03ba768b7575094f}
\pessHexLine{908574cb71ba9d2e1ca27a75cc22f51a05e31f7e01968c064c9fd1d4b88739eb422ca04b962822fd3e341d4c5b6f242aacde57127df54691632a32ee4b50c8289b317c9daa73f34fdfe8043b7b0167a70b919f566868d0dd599d937c6bae345a2f4ec2b317b562bc020ba578e74b39a53e64046dc88d3c7b519ec7eba7ef8bbc69c3fcf379bb7e2b32d7124a1d81b93aa29b8b993e9afbf2384eabcca4b2451d}
\pessHexLine{ccd52303474a12841ab33ef7538551fcc79aff53df583c9de0f3e2a369fe8867e1c50bca1caf92b07a5e6afc8d7394004f30caa56d9acd4c9a477331c80ef575ac5145e4bdd393b7fa10038a64ab2d5fea74fb9237c9c92b8df44ace981bdcbd7a9678b52c81e5b2440e96491269cdff3b51bc46a29cbe478972fa1f4e146f5ea2749649143522d72851300dd5d79cb77a395b7fd7974bff05504b0304140000}
\pessHexLine{00080000002100041bb9bfd80600006f1c000032000000757073747265616d2f5175616e74756d416c672f436f6d706f6e656e74732f51756269745072696d69746976652e6c65616ecd59db6edb46107de7574cd1874a80c4247ee8835b17751ca730e0dab9b81720708515399216217799dda52da5e807f42ffa6dfd92cede48ca166dc98d83f8c1b0c4ddd99973ceccced04fc6c991ac568acf170606d910}
\pessHexLine{f69eee7d0bafeb1c4f9155291c1605b8871a146a545798a7c91b2c9069cca116392a38ac58b640d84b9f42c133141a8169c851678a4f69151760e8f98c1708a72747c7676f8fd3e4b0360ba9f47e73165c202b93f1932429655e179824553d257bc0cb4a2a43eb9830757958ccd323495f091446a7afeb2937af142fb9e15798fe26557ed73e85e973f23cfd4570c3d4ea88abace666f71de9732ee853127630}
\pessHexLine{42697bff76dd745ea16246aade8d3d51254fc65f255fc3619e1375962e8557a8349f120f55b4ae233d39ce585d1810cc7e0d0513f39acd8986636217326f136a4d3bec7222098bb1bc1664f7f7111c9d9d5f805470216733597032aa0d13198214c0493c2c33352b926ab1d23c63053035af4b172c5c586dd414132ba79cbe820f367c7260256b036466e57cb456ccaac214221ea324f84a610933a2082a2441}
\pessHexLine{8a6c65ff340b6022879994868225b3992ce920254bf29f9161461f595511f164458a34b18e4c1dafe36be20934960432cfb48d3a487849e14ef97c4c0771464e0983aa52689c099033b7ccbb9e3a310b3a4653826097b27582699114e45d551b66b9d198596b96bfb1430797045f242693e41b7969d01fc7754b66e4325b488de48e6219d94371c5951416ee14c8a71fdfe1b2a2059751f744bdc710fe14b00f}
\pessHexLine{67ccfc0583d6a8cdd1aebf208630f0b6353d3c777ffd6cf53084fd04e8e70d6a59ab0cd3636775907ef0b15339994bc5cda2fc89fc4f9d8682979af61ed0e6746e231b6c589876221f78302ee47b0ab3f17438f4989d0b0c828ba059a323b826834e47b765085852a9ca3bd5ca2a52e19c6b62b81f362a84b31d500ba20ecf4efd273174a0f5420a21af4fed5977201875676490da1aa21e89c356f031c35af8}
\pessHexLine{5ac5c5c45a6256bbb556e294d30e1a3a7f4e34107a4d6571f922435e7a9cbd68ab852d4c16be005a8165c91c6c9366fde3e237e8e89f9e8555e9c95aea46e50e068ed1d68d70621469da38ddb13a8403b7192253b142a50a3955a4656466ca34d7c71f6a7e95ea5559b6c7b4661d65b7b86ab1ba495acb595be9b8e729a40051838a386a449f4961942c5c79246fe748e6a4e6f61cdd43955e511a9427f9f2b1}
\pessHexLine{b5ee9fdec341eb4dc43da8fb550ca323eab4a4de22e01f219870dadb83745cf3b281b31f725f3409ee7031ac1ceeedcd42df854c8af7610fbebb56dfc7c3d67b7210426bd735460f284cb29431db09b4cfbfffee0750b3c26373ecea0676551870e85cb8b6357070d5012a7b051648db1aa506da7aab6fec4a3e53010e8dd5036af08dee3180b15b4d0e40c6984b66145fc65c6f6af27a256e5aef65b700b832}
\pessHexLine{745b89cda1c1cd4938625b7483be1ebf444708fa551c3c7fcc1a3dd8c8e9e4f6c95bd13c4c8d6242279d62b655f90ffa38119490d4457a7a5d0fdb6914f508584cc016b378a5db8628c7ac60744924ebf2717778b1ba2d95c0c0a43974e20ffdf986627c3c0f6b25ffb728061d05a62d3cb4a7d1c99ad71bd5b291fe500217342361af9e06a102bce573c2bea621cd0d36fac43e75028b69f160f7fb657edb6d}
\pessHexLine{fa5a5dc3bb9e24bfa4c7be63bb194ebdfe7912c2b3d4675878f0b789b42f9bda96bd0d1d4b2b4a9a86416659ad14ba4972d69924fdfcd9d1f816e5cc5d6917cace629fa4a4dd77d3de5fa63a1e1dc0bb9e2bf7b2119ce52f181d6dbe523a318e36f4362d5c96efe6ba3ee5945216539affb95dcdcd8adac9a290d7bab7a33176f6da16f523a9cd1705ba7328e6781c575f4959a49a8b39752154a4073d840c77}
\pessHexLine{26c49eb6031f9df9b533dafb84a094295df7d3bceba05eb8da968717eebdc8974484f7e800521bd81690dfd977da36a97de4e61c3ea54654c79bec664d31d2d514792d6ebf5ed95edbb5f83ce25ed369e68eed052c5e2c3be5033c5b93767f2e8f36f832693267a2b1985d7a4a5e706db8a07bc53bda694aa801c9d08122ed554a73687c3b4752ef8c4daa76afc376a263226713f1c865de6f9ac9acb64f1ef4}
\pessHexLine{ca2bd8c8f96c4623ba6b73bcbd7ffffe07fa53a14f0c7eef8e943fdd92f2b643b8937a0f7c1bd1b378c508648a7fa475dda9b053c62a467560c5b1c83b774e7c198df93cbc85bb5b012ab8a65f92928ebfb88ad7e7dec143b275d360d973c0043f74eee1fb4f69ab6958fa4dd37709a94a56f08f988fb5b12f1659b6f50bc2baca635d5d1f236c6bb13a6b2c4fdee3631754da30a544dc879734220ff6e00f5a}
\pessHexLine{dcd4cc4f3d8dde086fad5f8f67b68f7fc5ccf6dd168341cf4cea9c1fb6430ac04edb5b40bd6ba70e8b68b4e7bd985be998b93983fa9d494299ec7eddf19f8eff00504b030414000000080000002100b8c2a37b7f020000440500003a000000757073747265616d2f5175616e74756d416c672f436f6d706f6e656e74732f51756269745072696d69746976652f41646a6f696e742e6c65616ead944b6fd34010}
\pessHexLine{c7effb29067171a4665be5c021d04a210a08a9f44183848420da78c7f656eb5d771f69ac8a031f0b71e3a3f0499875d23ca0aa4022072b99f9cfeb37e31cf6d9d836ad53651520cb7b30381a3c83cb28f11445c361a435744e0f0e3dba054acedea146e1514234121d8c1a915708037e045ae5683c82f020d1e74ecd49a50c04f2174a239cbe194fceae269c8d62a8acf3c34d2d98a2a859ff90b1dacaa891b1}
\pessHexLine{26ce291fa8bab12e904e9810eb912ef9d892c9a0099e5fc6b90a174ed52aa805f2f3069d08d6b17590a0f6ff4fa043fe9266e6af4540fedea8205ccbd861ff097b0a23796d950940b61289942d404849bc1223870b745ecd69f89b54136c574a59e3199b1217918728347c3880f1d9f914849130b54561b50252d631acc4201c12ca85d5b1fbcd615a290fb520b6f450b9d04c499a4d8516aea30faa50e8217a}
\pessHexLine{65ca8ebf1735821169dc6d0f705ba1819cf20517f390b454831a46b8b54e7ade6dc450a8a72de32e937d8224b22627bed46f9ad5639ef227447d9850c6f63126cd7d1aa8e87454624857a70c71b1ebcdc0da2156b0395063eb0bd158d7629569d3cfec3e6ee6692d7067600867227c816c5b2b1ddf6e0c981e0c19d0a78bd908f9a687e3878cc36398b7145689c59af270479676c87d5bd77bc1c9ba0904c8e9}
\pessHexLine{b4fc0e8517cf4fc0159a7ca269740b57711eda06392e03d9f24a9812574d66d97ed29f5fbffff8d6ebbebe15c1a925a4a3d7b8ec51fdbfd5520d770b1f57469eeaccf0664657723d75c2f8c67a3c80b577cf3adbe6fab46df437187fd6fbb7d67049af4cbad9d28d5c095911cdee9b42f42737512df845629cbda2bf9f6c009f69b984e0a4c3bda37e90545a62b733c6d0c8eef1c8e5ff02504b030414000000}
\pessHexLine{08000000210011a304df620500007815000038000000757073747265616d2f5175616e74756d416c672f436f6d706f6e656e74732f51756269745072696d69746976652f42617369732e6c65616ecd584d6fdb3618beeb57bcc52ed6daa84d06ec902eddbca01d067445dae61604022dbdb68949a44a526e8c75d701bbeebcc37ec576df3f597fc95e7e48a6ecda75e1645850140ac9f7fb791eb27d78949ccb}
\pessHexLine{66a9f86c6e6054a470f2e8e44b78d996f81c5993c1b8aac06d6a50a8512db0cc92575821d358422b4a54306e58314738c91e41c50b141a81692851178a4fe8141760687fca2b84e7df9f3f7df1fa69968c5b33974a9ff6b1e012599d1c3d4c925a966d8549d2b413f207bc6ea432748e09d3d6e36a969d4b5a12288cce5eb6136e2e14afb9e10bcc5e634da778a19360c528ff3bb6bca8588135ed7cdcf23b66}
\pessHexLine{f007596295d18654dcccebec0255dd1a66b8145b1d28ccbea5863bfb55bc4f327dce96b2353ef7247978742ff90cc6654943b58314cc9602cdcaa1062960c205534b28a454257d1ad44972e94629b8c16e9b15d6008a391333d46ed686a9199ac8105acdc5cced51dd335aab92420aa364050b56b5a833b09e9bf952f382555d46ac6908032e230b84ca156e6330039ad5188227d263ac90f60c855338e3daa0}
\pessHexLine{7a40e82baab6b4c171818362801aa27989c0c9e3544ad3284e5d751814e45b13ae31eee670f074480a1b903a3621686bf4a950738f5c2dac6fafb2a135b7a742b3ec1f45e4a1cd8d26f70da144beb9c29b466abceed850e214264c733df68e7e12700a2f98f919464d97195856c5a9824813a09f91b3a4ed67c44901ef7ff9cd7d9da49b4b707a46263533c51c568edf126469f91d6437dd8ccf9ec0b356b864}
\pessHexLine{b2b6296dfe3e4ad81f0d7ebb0fc7a97750086901e2211076f37dbd7576f707bbc1b391d3a9ac38a1546963c72245b98a90bb28ae1db0572cefe6f3b017dcad074ea8470beb81105ab380438bd59c2d242f753ca7ca51b11b9227663fa13d86d8c1f6b4c366e0f66b92e5c2607921357748f4358e3c95c6119342067dac34c39a94dab224d3ce0b9dfae7cfdf4340aab1b5b57894746e7b0973aa543b59d37c46}
\pessHexLine{d15a85e1d09ed16551b44aa1289086f7238a34d34b626f7d2e5b61089cce5b283b2376c0fb5ffff8d4ba9ad015585573069325b9e6164b4e4de8172b384b18519d1a4d56639dbb596675d327d02849426996b63bea2d5c59cb6bfac61b22374496356b7239cde9933017bb6c055f409eaea4c29bf6e217e930b099425255cbbc817caeeb871716271a412a3c144397ea09a79aa31b23f795de0a2e77098b33df}
\pessHexLine{96c4c6c402adce061ab7bedb0d2ecc6a2f20547c3aa81edfe47c3a4d2288ba7bb5dc955c1ae28f762497a60415457e0bba75f587a43352cec09239a3fd4ad2e45f2123ad18f90b607b3b03b5b6173eeaf599f271793d7dd312e6bce3343ba60edfbb0a61fcc1ebbeadfe67da0abc31448e126f568b5ce4beb0e1ba9f04e598914dbfaaa655f826cdd446b585912aacfcfd17dd8ae40ea90cda9da9b19ac15052}
\pessHexLine{6ee2598ca2fe748d368a091d3764bb7d6e9f1f74fd0e6ea3b4f3015fe7bd1b370c7f1d94b62571e0c1e0a31ef719e9655df79e34b7a221a8315791dd83f54b2727c59d5e033d6842d4de815785e12af52d4c26c8517fdabfbf024463b13cfb58def1e9b5e0a3f56449cf04c63ddfbcea3631d8bfb4468f02a88fd3d4dec47dc7dec187de0325bde1e8fd76c754d915792b7d22e7b0a252f0f2000ea6167cf5f8}
\pessHexLine{09ddbc31af1e5b42a58730ca567a20a9d65ce40de36aed5596de2ecb768ee770e66dae3a88f721fe5366ee53eb5db17577ec9ec1c7816b271b0cdef5eeee99ec362ffda23f7279d7b7e180aaa3eca034f7d38348119ca35e0fbcabffab3c84ce1ca8109b5e72a338a16e3887e81f57bd60f8f6dca67e24b737f95b909a289b0f8b4e147c9b2ec539dda93625ebc3ea55eab03e0e6070879276abb41f38ebb5f0}
\pessHexLine{2488d217032d4c5094eeaf1dff77f42f504b030414000000080000002100ff738a64f0050000e61300003b000000757073747265616d2f5175616e74756d416c672f436f6d706f6e656e74732f51756269745072696d69746976652f4f70657261746f722e6c65616eb5584b6fdc3610beeb574cd1cb1af0ca810f3db875d0b5eb14065cc749dd0760b81b4aa2bc6c245221a97df4710dda1efb0b7aebfff22f}
\pessHexLine{e9f02189bbd27aedb44d9045969cf96638f37166b807e3e854542bc9ee661a46e91e1c3e3bfc045ed519bda0a48a61521460371548aaa89cd32c8e5ed382124533a87946254c2a92ce281cc6cfa06029e58a02519051954a96a014e3a0713f6705858bf3d3b3cbafcfe26852eb9990eaa8b505d79494d1f8208a4a91d5058d225656426a14205cd7e5a4b88bcf39d3cd3241cf82ad5381cb9c72ade213c6895c}
\pessHexLine{5d908416673c1519e377515527e81bf4214f85a4f1099e26fe92681a7f83165079ab9141e1e860fc51f4314cb20c6364e222e99c4ac5123cf0bb3a611a444525d178de28bac650a4a22c0587ef0f4e2f5f5e1f5c8b3c1705838428a680a49a09aef6a19aad144b49010b2629288cb9db01c24de49de91618080a31cc4745f183a3c91c5226d31aadab15d76469f518269213cde6d4e453d432a580f1a6456c43}
\pessHexLine{af9c8d28e2a4a40af34a83e3e3aac0789655ad89395a2b7c301ec377e8e498b411c8685a10f4cc3a9c0b6919e08fdd8b4e2559c98c4f2a06f4a2c915cfead47afaca485d354230e270049744efc16246258d008c032f0a560132003a272cba8504f8059630c290dd518dda2f90937c2fd424e0379d4b88cc2d5ac694663cd5e83cd752147e1f13a568879d7261ae8f17d93003a3596abe35dbf7bfffe545767a}
\pessHexLine{a017022ac2e482293ade74c5e53c74437b26359e4c1ad113e81fddfc19cd48d27936b1ae352ac66fb2b9d9f9edd403ed933581350685e97374392d8872ecf684324c21c538bc0386c226052d3d4256854cc9680ea4aa0a77e7e167cf8f5fe168933a1ceedfff6943303a841f4c6e36bedb30c64b7f8c7d282ce2f173cb6f7fc1e31cd3758229f231b5324ed1f260830653ccfe162023fe1596be0d8d00b0c9e8}
\pessHexLine{d6844e4d06f103ff259d159f9fd096470accf5c19c6197202a35cb19de229712ac33a54fd3eebc98841885dda9387b57b3797c656447411a36f2b019b7a555707bdb036f6edd40c0ad6e5ff491f136e1c66823f11f8a7268e3018c28fafc4661abb98d0a5a96c4c66c6a991c446ed4c5b91f447713472eef472193f7f06bab19db6c787604cbc1adf110c790ac1033c526a7820c7ff6e973309ec28d41da0fae}
\pessHexLine{dbade3cb55d8ad1456a21a670224cfea1154512ba569799e2d77f3e5026ba011e8f3e3c6fd379e137469fb65b4a27ed1c8ee434f6ff79db37fdbfc37701387d748f7d15da0da13a1a0d2b276b56ec134375d4bc15d8df1e19a622783acaeb0c0e1ac31ce252ee442680c257715df71a60dde94e3dc543d9a387064ddefb8d002c59716681b15d0d3996fa85df41d375a88dbae2b0e5e4a1fb91941bc19c6a6eb}
\pessHexLine{2226524123b15fd193bce63033868cbea914315d2258d38836ccef5bd0dbb59ef8941bedfc22c93c687fad63617ed75d43a0be6b1e6b106adb19c9569cd0a5939d38c9a34285e7349fe623997b969ee188b60a46a930fd3874140c29e1e7fa94e05868affe1bfe66ec861724f01d1d24a9aa139c58a656e03fe02adcfff1de1685d821f27f45dbf6ba3275a11fc9e11e444364833100f8217cdc6663e28db484}
\pessHexLine{18b019a473b00abb51b6c8c78c9bb19c62bdf62ddf76041564b12bfad3c171ebc33bd5467a03f4d1f666b587adece1ae359873bac4f172689e9b6e9deb1e982efa687ea89b36c39d11eca01e37d06de4bf6fa49be6a6c160e7d482296e120403338a2f881f05b60fc8a528b1bdd8bb6c1f1a786a4e315af89c979464f848c437db42326deeb96e3bb551f8a20109122f12f7db40f7e6d9d2bfafa4a8fabddbff}
\pessHexLine{cf94b20669470b0fdf52adf1fbdffede0ef5d4aebef6ec5933b1f6ded969dc4dd36d8df40ff7f6178166981e2ab50f3c775af5279650ff93c5cb467d64059515388e7afbb1c8ed28bb3e4862f92dcb6e76f56eb91ad138e62ac4f42dd5ff478168acb89a00a34b214b52b09f68f62d4dcdfadbe6fe6291f0091d9479b0bc3465a5e6c89cac3d1aaec805dc0c87aa3bb729f7e9cc76a561d3af8d812efea3a169}
\pessHexLine{ddd4b8a937d8bd0eb0aa539ef51ed6b8d66c74bfd998c57f00504b030414000000080000002100a44b1fc38f040000210e00003c000000757073747265616d2f5175616e74756d416c672f436f6d706f6e656e74732f51756269745072696d69746976652f506c6163656d656e742e6c65616ec557cd6e1b3710beef534cd04325405aa73ef4e0d4415523290ab8b6d3e860c008048a3b2b11e1925b926b5b48}
\pessHexLine{7bed03f405726d5fcb4fd2e1cfaed6962c096891c2802d91c3f9f9e69b1f1f8db3335daf8c582c1d0cf8108e5f1e7f0bef9a02cf91d5394ca4847069c1a045738b459efd821299c5021a55a08149cdf812e1387f0952705416815928d07223e624251438ba2f854438ffe9eccdc5fb37793669dc521b7bd2d98229b22a1b1f6559a58b466296d5cd9cf481a86a6d1cc931e59a6a2217f999a62385cad9fc47e6}
\pessHexLine{f0675da0cce9421be196d5ae7706f31fc8f3fc9cad74e3f277cd5cb843e4bd99fc4a328e1599a50b659d69b8135a65e91d23a40ef7f1b9475b1ddc27bccbbbec68fc22fb0a264541f9f339ab8da88413b768dbc41458b2463a50cc1f43e55dcdb229dd74b26029e59c48e0e583c0d716ae4770767139056d60aacb524b411aad638a130114e59de429dc85504c66522f046712985934558005260a583517f405}
\pessHexLine{7ef571820c41836dea5a0a0cc68401c65d430febe5ca7a0d9928e8057985a4c23bc9bc34673e5af888584727ef969ae8d6ea4f9abd5778ef501541284b11b30015cc579074af80bee22d9a1551bcf1a8dd0983af282292e55853604a13263533043de81ae9af3679a0af62155a2a09ec272b24f2aa859384b4e2c490c6b1b9f4e876c91ac79862cc2933e3803838fd1155ca04b944eefa40d9666673203fbebf}
\pessHexLine{c1fb5a5bfcd0f29b94a5144f83a24f0a4ee082b9dfc11761df3d50f0f0c79fd0b135f02b3cca007e83fc1e6670fa1a722bd44262780b41e6fab28e125c694742b324e8bfc60b978832ebfd7889741e11b834d45628a0a79c018a4778a0ec88ba9163429103c0b57246cb905c47a2e88875a4601f0a57adb2fd489c0b4bddf12dd58b1ab6102453e4fc4dfcf8a1177aeb53120a31dea4c3113c926f1129852123}
\pessHexLine{c404bd8ea3c3e726dc8ed2f55a434798c090b1be53045be489b050fb9650782ebb7e3153e9467e8da0a0c084e2ae5f96bb519bf4aa6d8ddb201558c22f762f020b06eb16b289ed104e0803805e83ec697f4cbf5802d10c61964a0b4e4e4943c51c5ff69ad51dbdda4853b0f48cad5c976b366cb33bd8caf5e1863fc908c0c3e7bfca46c5e4451746e00f06124b17272a01e219f5cd304abd6fe6d186237f508a}
\pessHexLine{0ad6a20f9fffee340f3abda694c3e7395788b2a42a52ff3af6a87d57a42f36a83da2eed449008d05baedc503967a64efbe146ac66992d928f3ddabd7bda3f8c29f591a84339a8204c75618769552c7f470398d875164fa9f50a4b3be1ba9ed85fcc5f10a8da35b195237ed8df76e928fe813974de13badbfc57bea1d70ddcd3cf033b04297fa6dea1712ab8a6d768c997b32799eeb1b21d6837ac760b32d259d}
\pessHexLine{ddeb61ae396f0cd502c73c7a70fa6812f6ec9cc6444424d7e71e4dc26ddd6fd3e64093573786463dd7347368d1a16d804820f59dc792c5c4b5d33c983e04a59eb22f0e55cff66962dc16b6f7c5065ba11c1e86e5a5924fd7986e1441485bbba526c44bad1de9526e942e68436c97ccdedcdf8370bb4cbe6db5fdaf9cacbbd53df58ef58adb2561f07469e9a9aae8bfa7f4b20d6c268afbfd19a04538fcdab1a9}
\pessHexLine{fe03504b030414000000080000002100504a968a00040000320f00003c000000757073747265616d2f5175616e74756d416c672f436f6d706f6e656e74732f51756269745072696d69746976652f53656d616e746963732e6c65616edd564d6fe33610bdeb574cd1c3da40a26c73e8c1408aba41502c906eb36d7a5a2c0c8a1adb6c2952e5471a61dbffde21294bb2656d6c747b6873081271663833efbd195e}
\pessHexLine{5d66b7ba6e8cd86c1dccf81cae5f5f7f0def7c89f7c8ea1c9652423cb460d0a279c232cf7e4289cc62095e9568605933be45b8ce5f83141c954560164ab4dc8882ac840247e76b2111eedfdcdebdfdf92ecf96de6db5b18bee2e7844566597575956e9d24bccb2da17140f44556be3c88e29e7aba5dce4b79a3e2954cee6ef7c21dc83119570e209f307c93856747292f3f7cce10fba4499d38136c26dabfc01}
\pessHexLine{4de51d7342ab4fc530987f472d8821fa5bf7bc5b37461d3c33f7173d5f4a7c2ac009596757975f645fc2dd33e30e140b9901fd4947c0541981f4ca694f8897f0ab16ca01a7c464ca3c7bdc4673cf64e75cd7d4c4189c98507a8e16840bfce092190a223527ebbacf0174244cc6ca92381778c6ccc657b1727843ae6b4f85b1aa10f409347932a70dd42d412de0139a669016334dc6b536a5a09cf002fea08601}
\pessHexLine{c60aeb2d0b74a5cac247eda96960b1661412e98f8a9a470ca033459980f5a1182cb3a2899da0c4259a3cb256b10a2d2901872ddf87988cb40a6951a1850cf1f9aee797f01825f27cb421054aad36426dc0e97871bd0bf9ca1eb4dbe9df50e540197dfb1e9f6b6df1c38ec725ae5babfb70c30075f8a860016f99fb0b665d6808da1ca60f6a0e8b0ce8e7ee772f9e226d60d6313092aa8aacb46243177983304b}
\pessHexLine{173e86acfaace7f3c04361617143f12ae6f8b63f8c48d0e73f217f8615dc7c03fb573c0fe91acdb8d28e2c57c7acc3d9c8c1e9f55a4bd1fa4c78b64607e2484059021b62ada9e1d45b47768258028526760590c638069e891d8177c48d60b510115f2b3601d2aa63fa99681d43a88b350110dc4457805f9408faf97197ac5e27d827883488b0b881a2a1289c14668fc1dba29b8478807157ec2a5d181df6713e}
\pessHexLine{e6172c8eba4e207e2c466b3a0ab30ffe18dc76cdd561ac96c3b1f72a0cbb1a6957d2b8eaa4f19246e3782e27442a591366558bf97dfa4fcd2366672ab8c5f9341d2f07c3bccda1473cd79c7b6350f1d044e2d37f5de5f5b6b122c05cc432da35c8b74c6d88d15ac9b405c67b0afa6d635fc27999f6d8bf00f4704ca738546dbb9c86c89c84ad14ebbd1c67532c1db9a67ea607c56869eb35200bbc48aae9bc2e}
\pessHexLine{484e5cfa32ecbcf08cf1ca8706dbc63aacecd4c81c947028dfcfaa9ed3d4b0abf1b4517a8407a398dd4c0dd3a581c133b0cf241f8fbfffdd044e4f3b7aa11d3e408138ed55526809ed2b6dff813418d993341a41b14a13e0f3706896822d26447916c962a8a8f3966470069fd25ceb77fdc99aeeef3a33c9f6c6fcab8b7f1ce2ba5743e2d09971f2a8a1956daa6a95e4b4ca325ad2f1d727def07f03504b0304}
\pessHexLine{140000000800000021005c93e789830600008f19000037000000757073747265616d2f5175616e74756d416c672f436f6d706f6e656e74732f51756269745072696d69746976652f576f72642e6c65616ecd584b73db3610bef3576ca617aa9198c4871edc3a1d39e37432e33a2f273d645c0e45ae28b4244003a065b5e9b5e7fe9bdefb53fa4bba7890a22ceae5a68fcc241109ecee87c5b71f167c340a9e89}
\pessHexLine{6a21593ed310a603387a7cf405bcae333cc7a48a605c146007154854286f308b82375860a230839a6728615c25e90ce1287a0c054b912b844441862a956c42b318074de35356209cbf787676f1f62c0ac6b59e09a98edb58708949198c1e054129b2bac020a8ea09f9035656426a9a97705d97e3228f9e097ac5916b15bdae274cbf92ac649add60749a28a6026f9110f67fd0ea2d96348ba5875bbeac50265a}
\pessHexLine{c8dd86a78c2772719e4cb038e3a9c818cf371a49bb108cce9385a8b58bb973f23789c6e81d679ac21c34397a85b2ac75a299e01b0cdf695644cf197f25e67e212ed1c1a3d183e03338bb4d520d133b309a0b99816a320a620a5591a4441e9e989441d5248fcc2f2d996e6970c2f211f28c259c48a65156121d224805e798126b0df3284e9d1450cd168aa5f423a92a229683ae859d2288e48484c6b28c886ec8}
\pessHexLine{6d2109bf55115c0833c68c114d43bf1b43c82929145de984a718080914a1403952b589824b1780d78482e90530051c3133a564f8ce931215d5107693b74a199a2428625951c62754468ad666d00794971b03a0c0b24c7c3263c65389251108c29ba4a8118ee154886200c701d09f29e3977371765db31b083b0f915a9425388b87f0640027f0c0db9fc06441b629b140f9195f7df914e4b45887a05f902adcc6}
\pessHexLine{6ed6cf9c825f24fa1708e74c1a244408e00d94f03b7a3976298f1a5330330711392004e67724f1c63eb6386609cf11388ce009fdb573dc74f32a6c9fcd2a68ba28314fee02cd907610e369c1aa2e4ae2768e7a89332c4cf1f9e7f008bea7972dfa0eab097d7e66a9e812cb072e9d2b2b34c14e99061fc4baa6345b6700cf6b6e7735aaabcce00cf7f1ef7d388fde111c60da60b11bdee4775a73bcd520264ef1}
\pessHexLine{e98d299945973911e33f1812123701e41c3e6c0e189b688e0f4370c6d69d7b6f7f0e2df23f7ffded2e7f1a08573461b2881d0115150ced483346dbde2eff8fdf41d513b582dde1bb93dd5861311dc21dfec57e87fce82a982beb0bad6c856ba516bbac3a0c7d01c534e668b10f61bf64f9eddc90b25de96aa06e5aa2c3135ea063830136709ce82f952c26eb6ea9f456466f99db99a622238d4a9b0ad859f87e}
\pessHexLine{ed2b5ab53fa9ada396ce7f9f9e6b4cb8ab7ac6efd86e77ecb3d5cd547b7a81e977bac24eb89d946c91998ef3e53978903a34d9dc4bb0da102e0db6f9681cad1e044b3073a667f4fa23dc367a72f2b4a994aed0ae085f532f1f21e5429b235b4bd10a52c694a6ea329e3c7aaffaff8d4c36e81eb6c6fba5b32bb2cb8db8c7d96172f42db5c977d2e416e6dd1aa2f7d80c572a78653d57de32474e5d4ac17e4268}
\pessHexLine{5a86c3737362ca6459b85ead4d4cd32c28ea12e143a7a087dd337868baab985a9cf2ca52428be954148cfc485273ea7704cfd6a861072fdd4b37e5b261dfff81330efbe7f7628c5f71976eff32e1fc0e18cef56dc256e22d6dfbb867ddf50db8083d9cb416ef0f26a6c37de2fe3f6db9d971ec221eeed9e7e2c4ff38ede17d13d4927ff9ba3530efdbddd9bf38e8f63482b1bbd1f8cb11de625adbe341a25d96}
\pessHexLine{daeb4e6355dbab743533173ca0eb88bf75bb73cd05182fef4b716bbcd208981b6773b6b9fb677bb06d3dfb9a467a2d0e789fadf5206a23379cf637d1e6364db70466bb08671ad963b373b1599e6bada7b64140ca3cf6c068974bdd92b9f0f6c0d232e1caade2ecda3dc1d731841bd07947cd81fcc660b06951f6b6f1d63cfb0568e1ef83649b93e4a11c6c589bf7b65c21052ded8823eda0ede0897bb91ccb7c}
\pessHexLine{2d792d2c37cff9a64b00bd6146dd5d17d2b97bb954951346cd6fe75bc05a869ca1dfb43d0aacc94ccf62b69bbb4083816ff83601741ddd0698467a66093d4931f71dd731dc17494bd4de8e6a2f0f0d41d73baee6faed16dbc2350bf07d57bbd5616f03e9cb738f1d7119f379f349b6031deec34a94b607eeb4ab7b6d9d57371389f17ce5e38dfb1c64bfb66801cdb70ef8918ea2dc7c17da2479b4cb156db451}
\pessHexLine{3eab6f9b84cd2dd2b8fb34cab6f5c3c1217ae748d364f942c8d26a7cf69eaedf346a10871b24cf9dd1dd2ee020f36d5781d5dbd5e1c279d591dd7e2deaec8893c9cdb2b892d4dd9234d895b056c6d775b32f81edac70e9caa3c7eb43700da2b292e4cdebe0a152bb7745efd8d943ae8bee83c1bd24f713c1ed48de0e09dae6a57b8e2f95f3bed8e2f50041803cb3ff6cf9ccfb17504b03041400000008000000}
\pessHexLine{210065f418c9840600009718000033000000757073747265616d2f5175616e74756d416c672f436f72652f426173652f4163636f756e74696e672f4576656e742e6c65616eb558cd6edc3610beeb29a6e8a16b20ab3839f4e0d641b7f6b608da24cd4f2f0902832bcdeeb2904885a46c6fd2023915e8b5cfd097681fc74fd2e18fb4945672bc497c48e015c9e137ffdff0ee343991d546f1d5dac0243b80fb87}
\pessHexLine{f7bf86a7758e3f23ab52981505b8450d0a35aa73ccd3e41916c834e6508b1c15cc2a96ad11eea78750f00c8546601a72d499e20bdac505185a5ff202e1e78727f3c7cfe76932abcd5a2a7dd4de052f9095c9f46e929432af0b4c92aa5e903ce0652595a17d4c98ba9c15abf4442a4cbf2704e923996391841d8cb07ec2ae5996c95a182e56e94f5ce4497277fa45f225b8c353850533fc1c012f31ab0d9702f0}
\pessHexLine{1c85d1493203e19756cc206452aa9c0bfbe7020b29561a8c74fa6bb25a66c81e6e5f69c5927de14d8d6a131d4b7ac7080a5648ff09536c60a50839c9908a65452be5252a0995c28a29e6b03191c3cba4242fd50a4b3a4ade33cc3b822b72c525c9d05892309e69b79d65a66605545273a78dde688325e49c8e6b9299268f2581394745fe958a100ba36401b2c270a9bbd79b053285a40b49068117c1686c4188}
\pessHexLine{3356b1052fb8d9a4ced98295a829803076ca33d4b256195a1f4c61ee25b616d2209774195288650553a4c9d6290513ab9aad300512de0490c8ebcce9e4254d9cd5e008e6cd31e7e303b858a3c204c05efa84e407936c355c2a59767d4900b4e619ed0a41e031b9ed0e03c0efdb4d4f5a4993284e8e821b4f9a6d27edda4184c6074a13008bcd1890101ad70279ea645d0be28913330c25e8ca85364c90ebb0e4}
\pessHexLine{5420ec3f27642a2f4413e7db2b5a14eefbd0dd3fd28fe10b1badbd0db6d7454a864bfbe9d4de1acc3274ef98aabfb88c42176b4b2a7f6ba8d61b6fe4901d945116c65b9b7f992c2b0a728b8515d305d35c03d927821067e8a44dac16c67327f3b4f9dea078e4b3d8a168927418460701bc0487a1bd3dae0637b99d4a3b3fa76a08a798f1dc26effc4d9caf2e997c8686d48d0180214990ad995a51c24615d257}
\pessHexLine{9b37e1847517b7192d0a2a086df091a96486f4b758dd89423becbe13eb72c7c9f3ee79dbab83c99ad1adee6b5e37b9706af5a248e9d74bdbdf0c798c5383f0b843b50c4677e09d35bf7b85975427f135840a93e3b2d1e834dc03ef86abcc1ff68b2b437efdeacfbfe13133ce43a9cb8c33387e00f7fc8710b4f1a78162e2960f7bcb3ec5e3a558e1f87b1c18e13ba9a8a95fb60a165896acafe299833ba627c9}
\pessHexLine{869b64391cb99d7df34dd27e3bedd8ed008ee11e1c1d835a1637441b6cb937de9dea308a38dcf019310f387b6ffc436d655485810baf53e7f023d5f1c1f9f1aadcdc27bd2b3fa332713a5dafc9878bed28fcf89258cca7418f33fed6a0c797dc08baed24bf0a6e02856c2a3670db32a0ae28226141149daa3df14fcb7e3226a4089dc1f7936d99dff2bf611b1478663bea68999e78143dbc5e59b794f655befa}
\pessHexLine{eb1f9fdf8b0dedca68a6d041956fbf7900d62df0aa77e6b5d77a169ac105376bd70aa39ee7a88fb6aa0a691cf52152ddb0f4696ba4c6001e9aef52fb64a4d3eb5d4b753529becdb62ad8e49daf70dd45f7298e99aee1a21484487c907440261d3167088d1d635a238dd16a6a5e369406b86eb4e21a8b9d0669dd8e24b48497d4e441c892996c1dadc5cc718f1371d6ee712cce981b1e73e1f3ac9ded4033cbba}
\pessHexLine{fac143838d80738e1796ce7952e3a7574be1794ebcd251b702dbc134495e58696e0a0bc14969e8e7c6307a184b91cc573a808ba838b1a4176bc77e150d5ee44f1abe4556d4ae00844066b98b6411cf8f2ab0773766312a1acb250d6476f66b150ae86212964424ace04bb32591e314cc05ea6e7c7ae9bb71a5775642f43afa161588518a16f51d72e7f53b0689dc9880fe6a4424bb21341273e960748f6d1e0f}
\pessHexLine{ecb113e3313d16cdcfdba8816dd454e1f54977a7de3057f4c6bdc1cad7098ddb2656dd38fc20ad72673e4b4052470dc2f6e4727113dec703dde16cf329aeb82d5238ea8c5d4a78cb8ef810078d9d30ef57d5ce0b1865942df939a77955d03eff12ab071cb7cb84bae6e7e237f4af63a3ef62de2c3fd4749115f8707ba267da20e038e873d0f66f6edf0ae9faa5f1afc980d4eded2360dbdbdd9ae549fea7df65}
\pessHexLine{7f1b6b31f7edeafdbff3b2329babf7ffd1315614672bc90aed98d5997dd67dd581d372ab252752d93c6852bfea0ffe03cfa4f635258cfddb07d01d434607cfda6db141fd7bc711d89137d872b2a55011733af0d17d2dfda2b3fd281be161e31e6b42b2f316d47aada160e19da6411aa11a08f351175b2ad2ba37fc70d18d64f3f07864ff1c7af7fd1f504b03041400000008000000210017d4ea026a08000038}
\pessHexLine{18000032000000757073747265616d2f5175616e74756d416c672f436f72652f426173652f4163636f756e74696e672f4b696e642e6c65616e9d58cd6edcc811bef3293ac8658478460b1f7290e120d248068c28b6a2f1ae032c16710f5933d36b924d77376734c9e6b6d807089017dc27c957ddfc6972284bd983ad21d95d3f5f557d55dde7f364a9aba351db9d13b3f44cbcfce6e51fc5dfea8c6e49560b71}
\pessHexLine{99e7c27fb4c29025b3a76c91dc534ed25226ea3223232e2b99ee48bc5c7c237295526949482b32b2a9516bac52a570f8be513989dbb7cb9b77ab9b457259bb9d36f6a2d3253e902c92f97992143aab734a125554da382c90a5ab8bcb7cbb785b2a9754f51a6a44f3f5afd2ed72b55e5c4b271777efa45b5cd3c626c9f9fc77c9efc5521755eda453ba149f55995921cb4ca4b9b456a532f74fd66923b72452ad}
\pessHexLine{4da64ae908db3fece0ad70c78a6cb37c7314057411fef35b2dc4d240c041c1a5da090b7852a7caadf8124c4f7445c61b611762d929d755aa81929006ca73cd80b2c20c7ad29d2a49c4db1a14c4165a13d6faa526738c8df6726c5d55b9820c4b95c466ca8f627d8499821e28ad3d10c097f28587ba940559848f229419bbb9f8b823386b78a74c535d97de21bdfe11ae8935e5badc5ae1b490119adab41e8bca}
\pessHexLine{e8754ec542404b1bb032ab01cb9ec45df8f817bc110728a144889f7a39fea9850e09a6f6acfa9a529549ecbbf912db7d4f56d726a560f52587056bc41af919812336b04d03d28ca0c6001f5d492008bcd6063103da0b0ebab2f1a63685edc04bfccbfb7820f429f4a5b2926b952ba7b07a27f71c23f6982ac27fa56b221bd4fb98fa0034d05867004d8df8ad3a7b6e2550eee061e7aefbcd62230b85d0c2ab0e}
\pessHexLine{0a8fb568bf5c889533c0add97be5f1688d3cfa5dcd06fe395efe51656e67cf3355a09c390151c1d2894c594e835ad99d28a85893b1426f7c7577c006fd8d6ccec1821cafbb10b7d82d50a1e2e2b5f8fe874722cbda97a118d6cacd73da0385a982984aac2be5defba28ad30af4e67f94daf9bf281eff571bffe7a1f91baaf669abea52a2ee36ea81b2f98161120724cc93a67dc4a26f79ebe306a6202b9405b2}
\pessHexLine{c53faa3235fd13f08d9eec4e6ddc2d6da2a77b66e9e780fadbedbf52930ec82c008a5af27f8b3abfd587a68a352aa2311af64b2e898037a27bd944023fdf772fffdec483c000810a72b2f6c34e964f3b67a8e22e5506c69feb924ba4730c04208c3ca00c4a5d7229cfb1586560012ae112043fe2fb7d5876d3ac1a01c0faef4966be0c58fe582a7743266076a881bc46556d4b58ccd837b5f213dea28e3f3722}
\pessHexLine{57e82af4d57d5eeea4c64ea297f7246c2dfdf89e14a355ea0221cf23f2eb914a929b7de84065d80f2e3294c22e1b08a1e70e9f6cdc8614c688418b4b54b399095188d0757366be7e801845955dff2c38b4af58cf5164da97365bb82d45c0e785f043446d5f0032e55e3051eaca27c55ee62a630ab4484774b5f491a0bf0bbe7f25e8183d802cc4fd13cc6480725c5ed04ac8af2d380f5d144a6b6e231c30e438}
\pessHexLine{233e0ed31bbfe58a219af97e0bc604599e4d287307f4ddec47703e56f5a2b9bf1d8c0a0d100d983d994e89bbe6e32c078578ae0f435ef839d0dba46148b8ba4c5187db7ea60b0d812702cdb360366fd27318b281eeabb072e51732ab88d9e1546decae144e6efda41512a992c75ccbac7539c435cacd81baf7feab98359b263cbc79a8b4f5957622a95531a97f54b6cf5064b809336c6d5d716e76247430b242}
\pessHexLine{f57563a4879a8de094e02a9fe08a6f21a061a749181bdf7877a555e9ba5975e418675434f8b0263b527593e70a2ea6cb1a87803b2feca9c09daadd185d3c5ff1b3d43ec96e434a0b8d2fa7720b117b62daf233ccb8213ec20adff91d272dd080fffd0faebff0ca1e6415bee943dbd3f073d5beaed45ebb154993eefe5f1fba06d612ffd7fbd684b55831ddbb4bda8671434318b5ed3c2c411f6a04a812d46f69}
\pessHexLine{b923dfaeb01ce667cdf36f76869a50cf538e7593394fb4669f11270e6258c28b814363471b079f3152a4daf739ce562f97573f7720bd6f769f588822f11470dd5bba4db395a3901c0ff1033a2c48b6a6ec0dce1aacacff02a360b5a3efb8a949d786d761ce5ab6df9ef4f145dfabe73c9f31c7353d988f4d51f3ef8e9098ca4b373d0370218509203a37a6b063ab1b1499cfa291c3d75cd29f14c21c205a4b3e}
\pessHexLine{7507e6f7d527618fe8290fcdb01ed4d00350c1721cf4cfc19bf8937c5aae76b2a24fe1b4af0dcaa4d2a58f9cb71c07d7ad3fdebef203967fe53d163800629840cbc90062baa32c69c704118d2a3c4e487f102433ef8fdcac93e152457cb8ebb321f26478ba43cc60a92e42f71fb1aa9f8ac52cdc16e07577c8091f0fedc1225a323a6c9c4dc83c74f3fc685f3ce43fb6918905fc3e0b47efd0ea9c34c0f4e378}
\pessHexLine{39ea6e290d6b39918452bc426cf461e21b48e74d9de74f4d289e79eea910b3b22eb814b5092b98906cfb102d0f8c1fb91c13fa19abf38d81c239ec64bb199e04223993678429fccae15c1989989c38077a4ff5757a9a79f7c4e2c0a2fdbe8830b16ba328cf26bc6c382f561713d9d9b37a30a1f886d73358cc7590e3bf79b8be19dc5f6585722e9c14647b83e4afedfaeb167bc43c5dd8c4df9931bb0cafba24}
\pessHexLine{1a06ca165e5be55575ccf6aaffd90c1dd86c7140457181c8ee76c7c071550eb338f64c052932570583727904b9f020e6afc51c86b360a705329e657864970fea914eb062772ff1996310dd7ffdfacb7fc4071c89a62ec23c1dfc8b01186efa375fd774f2f87b7c65b60a108959eff085f8f5e7fffee16cb06df1dc1bb66e4b88e14dc177ba4cbc56e71475877140e1bcd3dd85607f4595d10619b071fd45e8c0}
\pessHexLine{ac5e204333612fbbba1862f4fa4fa33749f2e7efad2aaa1f04202be450df3f869b2f20518c2c1acb17b3d19b292481ef6bc8329b3c20c55d2cea739d8026f5f9fe2cf3140019aae48b55248a8768cae86e0574bfc141cc1facde762f4788be4672c21684c068c11c1ae813af521c42ac7fd53db49ffcead603aede28f4fc18dd11ff0f504b030414000000080000002100ff11dc10990e0000b24200003a0000}
\pessHexLine{00757073747265616d2f5175616e74756d416c672f436f72652f426173652f4163636f756e74696e672f5265736f75726365506f6f6c2e6c65616eed1bdb8edcb6f55d5fc1a22f33dd5965e3873c4cb2419ccdba35603b69ec3e198b3147a27614e8665df6522780631481fbd6162dfa98a2e8435be407dac7f44ff64b7a0e0f299112a599f5da6e802608bc23913c3cf71ba977f6bda3bcb82ce3d34dcd66c1}
\pessHexLine{9cdd3ab8f51efb65138a7b82173ebb9d244c0e56ac149528cf44e87b9f8b44f04a84acc94251b2db050f3682ddf20f58120722ab04e3150b451594f11a66c519ab613c8a13c1eedd3d3a7ef0f0d8f76e37f5262fab65bb177b2478eaedbfe379691e3689f0bc382df2b286093cab9bf47672eadfcde2da2b9a356cc386a3477929fc8f0131ff7610e44d56c7d9a97f7c26b25a83e240cd6e0bec4deef37a93c4}
\pessHexLine{6bff135e73ff7e93d471256aff131155dee48c23043a3de54e9cd4a2eccf01ecc4bae4fea72530d8bf9f67791cb66ba6017e2e0ac09cd7627adaafb238cfee66b8b7f7cefe4fbc9fb2877519073513483f0a3b6fca40b022cf93caf39e7cae5e7c06cf0c242492272cae1807b18250044b1560969f814a880b113435ecb04fe0823c2fc33803ac2a509f26db07b262d025020fbb0530cef22068ca526481a816}
\pessHexLine{ec7c83fa5294f93a11e97e7e9eb5b3ab1ae0b035f036ac3cb91daa57c55361edc3d8f1d38627717db9603c0c634467015b15a256bf79067b2287192f85073345c9130306cb0b7883732b96672c0e8114606da27894f0b548709f471be004692dacce6a1e679597e5600d67623fe0601e8004e317c82fd81280467999560ca604795ac409277cc445c1b34afe444a411b17801f71db03c0402a8ebe2fe9ad2f0b}
\pessHexLine{b0b324cf04ca21cb6b83e9c035c09003230155443b10be34ad4a0438c1f332e056058809c31e5011f6d96d2d5145a4084f8141e79bbcb2d88b2c8399172095f5250900bc4250c3738b0761ee33d859d9135faf4b71c62c659ac9596cc98ef5bafbf862ce96874cab2b9be925649f04796ed261c2d4942017b544809bec89d452b40f10c813182962a0248f1872b1afa912ef8f1e835080f4134d4128225601ac}
\pessHexLine{44d440e03337ee5fb119415b3237de0cfe9b99c8c0cc07bc4692df9d1bab3a6b832158d59a6fa9ad9c5950e4ae44fd231089b8e060d1d68c29620d12a53bbc197992f92e52e62db12645b423c12d5a198237135cbe2e1575184e3849b627ce3a4ed1ec4da931536a60b96282a4a1387621644c5216b4abe77f35683a92960cd1080809eaa6f3277185d4d5398b21dc6a776401226b1cd7cc3cba8740c688247a}
\pessHexLine{e46e158ccab96ecb9a228dd6132d1f377112823c34b6ca5d44659e32d02b70808a38838c1883804792057761399530445f1297bdf9e0abd9af4599dbdc00bf1767c0c985876e55b28fdcf9864be75a8994a3c766228ac03549b611976460aec69561293935ce1ff69f3f4b056157dffcc1c12758fd257b7cc20e3f6407f2372c04fd5d2ee50ff439871fca1d98e14be41cff5df5f716dbebf054abb4fa687e9d}
\pessHexLine{83e1b014e24adaa468d8f5796e796d6473eb411b0cf810fe6474920e3be125caaaef1e046473835807617003a942bd41a585600ace9463e2a2645cc03000cd4f054e6b190db86dd1c54444352598d7b630b9f4eae53f6939f1e638c58493bc4590f0aa92241811bdaacb066c0e5435b9245be3ec29454069a12dea491cd5472d8469225c0e62e677fb53186c9f3fedb28afe48c9834454687d12f218e912d314}
\pessHexLine{72665b377d0b690f5c440539e009702a4d39b9f495b4a257f4eb0a2bd353cf0e46e476c80e309aad2f3dd4f1b4608fe5b2131d9a118f7d4bf52c7781411baa87069d026652e456c834c8fb99a4b546f43ac8332c520e1e685acaa875e0c8000ca30a6743c1303ac1ffe53aae4b0e5ad841b37cf75030db930a52b61aad56b37f8c125730b3a4a7a0ccfac49aeb4088ca49c5911a3ed40bc1ccb35eea91803372}
\pessHexLine{ca7cd13161d18bf7ab368f01c5707263056965b44b407b755e284ddec20a9b5a93cc31ccf368958969d49f39fd9f893f28ed06a02c95bbfbed5f68f6680a699326171994d14e7dca3aa995e7d791d9021215b1124f57aa7df040f8d5659a3240787ee2763f18e06f94556e0f1843c9ca357b8a7140af39a8c6cc570afaa8f33a52ad02e9010cd3875a2e950eeb3cae375d655c5170b633a4ca4cb84d06c122e0}
\pessHexLine{f40a178df2e9d9dd2c141730f0086ac0afd8e33b10c8b01a94af4f76b20915b208903b8971b2f2eae5efc1c5c1222a51e937f2d418b01698b3344bdb7807bf371cfc276f909aab97cf71660ce53f3cdd918c200c17ca0fb95181852ff5c21e5a6a1d632393b7a2ca30498090a256a8376123cbe816db068d4561ec77c3a807720524806901160af9a07418f4ee239c5fd60aaf5240b219c1bf1b6383364dd47a}
\pessHexLine{a8f600f558d1ea05ad59748b4e94d272851632572d831cf0cc6d97db8aa3572a67e7d3b593c3054b2c2c400860e07d7fc6fad5e248dc4178239e28ab00e4ff9c626799785d7a39782248671f13b94aeca65c87014d95a39a310e47b4a594dc89413b569a43b6a8cd693db2031fad168106ad5d0a1426a7c2dd4d98b56f77058b45ae6c9d18f0c4ca31afa759047f95c5c9b6d25261328322710b77283c636c8e}
\pessHexLine{9291fd022c25de9aa034ea0aecd260673f85da6316c77b464a6346a67132421f2f0a91855b92c0282e61a34a0033c2eb11422bf7f6d46224440da911fda8813ba870a04eb5fb6ecaa0eafc6deaa0db0e73ab2419d9789b56504b824deda39443f52c76c3ac4f52bff5d145e5ebb43e5a626d17b5038f7749879c1ee8ba3219d6bc23d84e0ac62af246d3b7372b3cbb449c106527cb1996884a8a7691a8654af5}
\pessHexLine{e19cedb519cdc836ad9ed8aca4b681cea2091599680ffb82bde681b3d7ed3096e9e6c14e69f5cd4c85a02f904b96bd38ada1cf9af00b1ed0c99da3af0aa5c93a866a657da9bb77ae2eab8b31a900f1ace4e1da8d224ccf3d53aef47ad825414b96e937da91bbbccec87ab6e75c65e7171284e30c8620a898d7eaf7cc315331a00b8f7da5d7683ad6cefa888e415185fcd537bf4369afa0d8ca8305c3c72154ac}
\pessHexLine{c8555dfb9928a17e45e530ad0ce513e6828e18559a45cad39e111b9dad9ef61400f23a1d90ed6aa05bae1257d94555cb7c449f75d006fa22870c5bb2cbfcaee63241ab0aee4b861106aa370c41f8285d38f9a0158b37663b1f7202cac62ddf02f5d9e6442eadce79c12c6b709c09b8819ca8711eac342275c9019395c4e28e041a6f1e12d8161ca5b26adca7157a96bb369aeadbbfb12e0d6e6a8aef10e5ede3}
\pessHexLine{db59bf6133b75f6979bb4a40583fc8cd6451b4ad55bcb58ea3d2ea80cab161bbdb5d7bd2d6551304135b136dbb1e411ac8a8957b7888acd0927ff6d4380d5bf56393457912d2b8f21b881d95c7f2e2c40afb5a6ddfbe0d2fe699259d270579092ea100ad421f2221864692d71eaf58b97de7deaec38f5dd2399dde4be7d06d63288e2c590cc6f45bc0738777a099ad5f904a848e01f8666f24f56b6194840b43}
\pessHexLine{ef942b40352080f2dfbbbfe88cd60110a72fcc9a6fa1972d0cbdd2ce1c854ca7a1201ee9021279c682675ffb5993ae61445d7ed1e7ebdda19f3359820de2285a6db91af06c8bedeba247f5b3ffa6a65e7df347d900543179d0a2c599d34d5aaebbb4aa01d2855f0bf199cc9e94179110c87dcc751e1552f7c43a64a5cb46ac5077e048dfe54b833f682b699ee53b04bcab175fd3b6f8835ebcd02f5eb8d966a6}
\pessHexLine{514ba681b40c8407a0a7cdaf344c63fcc5dce03caedd73cdfa5a37ca2522988d205989cc13acb0a50e5c633cf0b5ef0a81be49d6b457832057089c87d6b672c1cb9594f58d8f8c5b8db1638a75cc612ac589a7fbbc7481c64cac5f378584c98d495456f37a681cb952a0fc3a5ef6ace5e986768cfb8a0f4d01c9d2c00e488ebb79088230a1f038f763dcc014ab5c05ea2e61e8d18e236a98b4bdc79e76fc1a8c}
\pessHexLine{6a4fc556329bd019954a4f80563f2d4ab9d9d5b77f9f99b06080b514ccb5731b4ce9e85073aebefd870eb895ba96791188aa425f8da74e8ebb8aa58864c1abee46f58502d93b5a71ae765d9dd6af723269baf19dfa8a84f5d2e1ba3f60c3ac6ec9beffae1717ba088c129154b50298a1043ac212cd25d08c018bd70677e7fdacccba374189e1f8ad44f2a1d6f5103df9d0249e392e47dcf056c878d7cfa6007d}
\pessHexLine{f51801db3ccc6bb9b832cd9ec189ace297bd4acdb15fbace66ad1927d39c5179f29870af7709f0adb06afc4c4c578bc309331b28cdefe54ad6147d5446a993dde64879a10ecb6653d78d06a8cfa70e9c9cb269b3ef69dd1df13b3793c6b6fb145bc5b4d3451a83c4495eaaf263f4cac9507cc6190ac68d87ed3d378939a6b45df22a6ff819ccb2aef150a5307a4dc9cd87b72ea837668eaa48d8453ab32d3a61}
\pessHexLine{9be9e809aeaac0e5b84e476ce1f6eedf80417667fc8f27515dc5d91778e5ff4c28a47cf114e3a269e8b31e789811f0325c45f2cb14782474896879c18754ec412e2f9c06969ba1ef02a8908c62ca8fab812e9a59f108ba5be2ef9d2693f5b87fb75bb1cd1dd9f7cdd1ad19db5d8b8ba33626bff05065b5c0bba8a1fc88035ba7dcbe2aa43fe670189abd3724323d64a268daee9ebda1e0fed56eaeb04de05c91}
\pessHexLine{1bcbfc910caf77e28ef291255341145f53402edf758a5d941ef6a7f27c64c97e0e7f75129013c1f09648377d9af149d0921d75ccd36bfb5cb3660da0192ab1641215bfabc5e6dbdd9c81cd368fd68ac9d7f79d89744dec1428d8f394d4b6c54da7b8ae4cc36c86f6bc1b2f8ae4920d3d0ee6dcaa8aa24c3f45f329ab4d8cb7a5f235de5ac7ea4a5550ab0513eae32e2895cc2f857c58884a8339bf0523e01586}
\pessHexLine{3ee97f3f78ff43d5cbf812642007ae9effeb18ef685d3dfff7bc7bab3719512808a90527aefdb0f42a8c5321bf24c36b75bff9d3de0f4a950caeb116d11f154a8676c1aba614c093fa4785da59a10caefda850b64211077fc0414f6d6b86bddd32fcb7a75e34edff3af861bafb495c418e0b29dae0a317601bcf30c72df8258bf252b62839bcd888722177d557e2d52767d495b39b93dd77137890f5da3fa208}
\pessHexLine{21891425d5a3ae4f292490fb66252c07ef0f1a02f268b88a250b9620eb0f587fa5d6beefbf333ffe89eac1449904f73fce706ceb6c81ca8bf3412ea20866015daa0d7ec8c65a9fb8bbd5ccb6bfb159741633607fc7bc017627d892eea331d1a1d5bc9b0f177978c9d3fa8c1b5f98dfa7c3b3f75f504b030414000000080000002100c20350ed55080000561b000033000000757073747265616d2f5175616e74}
\pessHexLine{756d416c672f436f72652f426173652f4163636f756e74696e672f53686170652e6c65616eb5594b6f1cc711becfafa8409761cc1d496bd0095666109aa20001b2ac588a7d1064ba77a677b7ed99ee51770fc905720c02e41a20675f72b0ff167f49aafa31dbb3b30f3a8f8bc09dae777df5e8d6e34976a9dab516cb9585bc3c81e993e967f0a7aee2af386b0bb8a86b70870634375cdff0aac8bee635678657}
\pessHexLine{d0c98a6bb86859b9e2302d9e402d4a2e0d0766a0e2a6d4628e544282c5f385a839bc7a7979f5faed55915d7476a5b499f5bae01d674d36799c658daaba9a6799685aa52d123069bbe6a25e162fa5b059dbcd510d84d32f995dd5625e3c6796156f5e335b3ce70b93ed3a7d21a45db7bcb864ba3a248584bc52cb2c7b3cf94df6082e6b45be9635334694ac066395664b0e66c55a6eb2ecfbcbb7f4d7f7208c73}
\pessHexLine{b4f40c37aa64f3ae667a0d0bad1ab85d897205ad566a31a9f90daf77881426c3880a8a32c0a592c6eaaec4330325d32848c97a0dfe63a791af120dc65b2021d2bf94d0326d45494a4fc9940c7326aa0ef3212be0752d5a3c9d941da611ca547a4c16aa914a3a93b82c5525e4d23c039790ce9c668ef3d449bb6135ca35bcc1e488d2c09cd74a2ec12ad22b34d4cc223428de95b35d7054a331ccf475c510122a}
\pessHexLine{c37f999e0bab2946a8b3e67a62bab6ad05322d94b2adc694150e14869716fdcc32c91a6e10713c0106a56a1213e5d302ac6a84b5f87bbe8e668cc24d8e8810061f44541591212bfa8a91f2e9c5fc71cd330052f55a81eed0f18603daeff900fe82058100f524ef56693495e413a41ca43f5a414cbd84792fe02b493583673cb1dc85fd19b4ca08b44dd83549bc1115392c81a845a4ea45062139a60113ca6ae2}
\pessHexLine{9ac1fd5ffff9c9495075813477143afeb1c3bc73508ba15ff4030528f41959b1407a4e89e61bb19494319231b915955dc1add25512154ff12d7e84dc130ca5c05c512f410b8e880a746f8fc9b36c4946238aea5add7a14c478c74686873a742672be65eb5ab1aa077eaf53b5040ec823c12c20a2d756fd8070c4c8f42543f1b3b7cae76113454c15610af29a2fac6fab6361c1f79acb25ba75c3a940499e92d1}
\pessHexLine{50ecbe0da973404fb28c67df78f23c70fba0401e39c6ca36088dadc239b1e9dac6322a224a02b848f70a7bd6af03671efac4b7bb12e281efba1846c8613eaa7ce61439026aa15cbbd9c26c2cb141753d4419158203fddae180aa9cb291828a2d90809aa0723561932cc53e7949cdee8dc20e04f942f0ba1aa8726d9a3c79ce4b51b179cdaf3ea6cdc907da37a6ab3b56ee2e7d6f0c86baafb63fbee77758ddfc}
\pessHexLine{43ec431577b51895876674ffb77f901dcee0c205f3fc0ff0c4ff9cfb5f4ffdafd84292e2c7439a7138a796304d4f7a7e9c37aed691d2fd11f52475ec4d4702f747e01c55e72eaa504fb19cc854f824fe2ca2af9e36964c5231484fbf7a42e475075b9c693d84728865e024b82fbf8ddfb69847d81ea00df9d3df9b243c9c7a07c8128c85904cd1becdd70cb161705ff980c6370deb4171edd23fdb8024e0019e}
\pessHexLine{c0ec1cf4a2dec737df6273b841c587b90e4c1398a173b09198ef00df09aad80dbee3d66e8da0d4f83c412da908740725ee1f4b6347c6d0272d81e7b0dd8727d658d59e227aa8bebdd36aac695888272ef9e3423ca2efe0501beb1c1734e93d5cd04711f92b26df2e8cee6b14deb23d8de288510f9a8e63630e361eb26728e508be0f8fcb5d28dfddc37ea5e2074dd0b1f6833d31a273d813a32159dcb8e7d84c}
\pessHexLine{f47a6bbe6250c35a03387df1b8bf1b84feb4d997c3d0f50ef9534c254e746a50077aded69173f0feefff4273bf3bd60f67e728815a62cdaf5b757bed3a638efb6a459b0547694fe173c8a741ecc96060fb8b4fbfc405f7e3224a7b23db738928e0cfb2a345cb5d4b1886434b9331cd412a8b11aa04358748ed57da552a45f3a530c8b57f6df1317f716060e4fe1a390324da8a8a0b2b7dce8fc73004f1fea79f}
\pessHexLine{bd6bf8ef29d4f65a2daec3bf31c7c2bc72601c26369575ffd32fdb9336f5e31ae5fc67bee48370a4121ce309598d20ef3d1860fb8badc4b6e1128357774c8290a51da75975b6540d3763600f1c12f207ee2fba07f0fda293ee8a5cbcdc50eff387b281f72de4c312d62addddf07ec96a3c6078c95f53a00a7e47cb25771b72a9e4525fe8a50fd7a2939086f44138c0cda90fe04950e702886b3ad53f1b97083d}
\pessHexLine{a9e0dd1e2f0d16dcfe8e445e6fff70e51455aa6168f05eb457fc08da131490e2877b1593f05518ed638011fac582cc1634f1fb2b2cc1e8f301d62c796a1016542d29dda9e746f8e3a833d40524df2e84d4c5ebffbeba07114b051c2b152c13e742901fd04696c2fb54e8e900e9a7490ff8e051d1b7408789d80581baa0e604743c4c1fad34c7e505bfb961e89eba5258ec0ad2c76b0ae4ff180f9e53c898ef7d}
\pessHexLine{d327cdefd1a0f7869cbbdc1f0c2b8d2b1c13d85d8ba6d5102c0941bd723376d356d27bf776f549ce2b43777d7a51b67ec2c46996955cd44834c181c8b4b0ab26be40bc5b09434f056cd7ab2c3d58b84d6ddf3ceff794067f377bdbf9d6bbd238552917ddc7fbf4f97dbdcf528cc36c57178d321f7879a2acf6b700979e1271896e2777aa7d68885770df7cf3c881c3f15a2c6846d2fa7168f33829a6010fccb7}
\pessHexLine{cdf7f1499d34d2cdf00374860234f88e8271048b91cb1b8864199755ff64b27944b928dd3d0e69ddd10b71673b4d4fee1b988d01d0b025c6adabe8351dc26bba7f8167f1697ef3728683a7696bdedf0f8a3d17834f37d7a5adcbe0efa93f9fc3f4777d467cf4bc916fdcab965b580dcd93f4dd0bad5371d9ea9f938317478d4b57f5e9d99933e1ec6cb40fb76e8dee23be62c63d24ee7c1fdb7e0c3ba47ec7ae}
\pessHexLine{3e3dfb8cac387bfaa98fc4200e5c6ba567d86f7f94ea56faff7c60c8846a1e2d3b42496396267764a760bab9b1da55da39584d1d5fc8ec51b9e2e58fd118d5b28fddff4d3ac20ab3517d21acf1e0dc0b453a4cff27027f67ff06504b030414000000080000002100c5f10dab75040000070c000032000000757073747265616d2f5175616e74756d416c672f436f72652f426173652f436c6173736963616c2f}
\pessHexLine{4d6f64656c2e6c65616ea556db6e1b37107ddfaf98a20f95006b1df8a10f2e0c54556c2040dca489d097203028ee4822ca25195e6cab1fd00fe827f64b3a24f7c295ac26405f2c931ccee5cc39c3bd5c542b6d0e56ecf61e667c0e57afae7e84df42836f91991a9652423a7460d1a17dc4a6ae3ea044e6b081a01ab4b0348cef11aeea57200547e5109883061db76243564281a7f3ad90086fdfac6e7ffd785b}
\pessHexLine{57cbe0f7dabaeb2116ac91b5d5e2b2aa5add04895565c286fc81688db69eec98f2a15dca5dbdd216eb5f28837a259973823359ffce64c0a32bf7ccefa5d8d4efaddeb08d90c21fcaffefe9ee5d50dc0badc8a772de86b4705575b9f8aefa1eee7583726151322f1e11781f0d54ded0062deb6e2cfbcd06c92e6f53cdcfe800091ff0fa0f543fb87c4735e0f6cca0bb003326040e5b2a527057450bc6b90eb454}
\pessHexLine{3be05adb465000ace1357ab4ad50c2f9586a91360482de68a13c34744ae887b44f1d237fba157fa66e1417f68c1256dab64ca6c32db9f5b8788c6036a083e7ba45f753ec9fb0910141faaaf40dc2816184b5dea62617c55f90630f4c01b3bbd02225e5823152906346fb4038cabaaad67be255798fa8a3d355231947705e5bb6c30bd8116c14c7324e3c226cd01198967cf9082f838df015a56b243e472cbda6}
\pessHexLine{bd27826dec12d199fb40ed4b9e534a1167c20badb1e873cf98a5a0686236586da8030db30223b8b113b148c7da3e632a2635b64ecc5574e04ccc7a646be4d20296a7e4914ced0255064fc2ef1353c8d7c1d0df8106293d425d074b3e4712b81a285c47f6dcce40590f6a78671273e1698f162b8094412e3d075f0c98243e30c5231585e232345d95d4ef3e8fd861aa8c50ca8101d6b166b88635e5dbf97f8d5c}
\pessHexLine{346c23277942cb0ed4381d0c397ba49072f49508372aa8f3bc1a2e4fddafa214e210fa1204954a3f2c49867857c4cb9ca3bdf3a98fd643c6b75f2856b91a93e8a2bf2b45dbf56a734864e8ba99599043086582ff984caf3ba8fef9eb6f58a5adcee387a4a5971c267695ee48865ff7b79e8a8f064d21eb2cdcc950802d692786639917dd58ea51c23802721366be6f76fc9da7d0b3a2c4743ccf03381dbebfbf}
\pessHexLine{835999746951a4db21373604b015de6724b41a52cbf135e7c15a24a69e34728acad8bb8a6643aa17e1534ff3cf272aa95f644429e6e31b59d2b1046c0d71b02b240f28ae9567148df0077c461e7c12452a220dac93b233e63f7fc267a31d0d3a7abd48d7c23fd074095cd0edcfbdd61bdc7631afcfabbd13e70ddc46cb234d8dbb67847043f4dda27dd3e135a5b3ef5d2bdd32dfbf6a471c3d6b3490eaac45d1}
\pessHexLine{d3333655376be2ec2538caa7b00376f2c0f93d0d9fdd7e1456a18a61cc7e3bfe4aabf8c4743d8ddd98a630cbd89f0cb139d506301ba6d6b971339f28ebbf85dffbfc1f4a3dabd2cef7572536ff261eaebbee4e793819b267c9d8437634566f8ad5f188bc2997a7b44b17a315cda9dac47773f692c5fc68c4dc14abe301507ef271a6e21b94be750ef133e7f8dd2ff8593ee312db9611c11e92cb87e1da43bef6}
\pessHexLine{90531b5a9caceaaed1d770c7a48b4952d2477a417ab64e0758dc2dbe51fe05504b0304140000000800000021007a2c669edd060000d919000033000000757073747265616d2f5175616e74756d416c672f436f72652f426173652f436c6173736963616c2f4f7261636c652e6c65616ecd58db6ee43418becf53fc880b32d234bbed05179506514a2b2aed09baec0d422337f1cc584aecd4767ad0c22d175c22}
\pessHexLine{211e8837d927e1f729719299696661252aedb6b1fd9fbeff683f3b4ace45fd28d97aa321cd6770f2fce44bf8be29e80b4aea0cceca12eca60249159577b4c8921f684989a20534bca012ce6a926f289c64cfa16439e58a02515050954b7683a718078dfb2b56527871757ef1eafa224bce1abd11529db6b2e02d255572f42c492a5134254d92bab9417ec0aa5a488de708d74d7556aeb3732169f60d6a909d97}
\pessHexLine{44299693327b2d495ed2ec9aad39d18da489272368c0a1a4c9b3a3cf92cfe15b9a9744a20179380a06013451c13dd31b34aca035c5ffb8c6bf3595b5a49a682678929cc16d43e5a35b5f919c422eb8268c2be0029416f986288de66949b86286084a728f8873a0fc8e49c12be49bb47c15508419881615527945f0774d24d1b47c444a504d05460523e546a08635958a296d1454a8195509e185dbea2bace6a0}
\pessHexLine{845399f135084e5b1139e15c68407df99a5a4f2239955972bdb1e8548d2637e85a9223300a1a85f098538a5434d2137973cdd01d8f73e0f40ee38674bb4d9559d773a451b541abf39971c7115cb2079435c0d4fb4169d9e4e839eb208b874153ac7a0e0aaecb000585d0e20512b23b0a6d34b86078290a5ac23d9a49130023ff954387a14c0321fa30c6d6dbc1f84ac8ca8ab762007e015ad5fad133791dc16a}
\pessHexLine{352798150f3645429418e60443e00117b8410bc1a9eb928543adc75a018161aa4200c3e9d09e36b6675e93b7f7622b3a4ead02ed623cd73d9347b1d4698061979674a55da9188bb770ce62f76e3be01c7df140728d669b100aee4679dc28b7c65cd188c48dd966aa83cdaaf2f54ff4a1168ace4dc940f732bdc4f86c7286d1f97370794157185b86ed762de1c36f7fc0dbc79a5acb32eb3d587c0517de8db8d6}
\pessHexLine{466d8b37eeb71f99e5ee4f2230112e78cc7cb913f0e1f73fddbaa7b0d6bf22361c732164c1b841d927b44b3c3c6f564d8a7a2d0eb3fcbce5fbc9ccef44ecc520d2a40322a2b568bc19a7980d3d40df87ca072b292a2c526549e511290a6c53cad623acb192ac0f04e83b56603e5cebc311fa91333d09a048c45e846255fefecb2314137755cce5471435d8ba586150b8b84533d2ca2abe232d8d41a808404c64}
\pessHexLine{2946be6c8dc54247e595977ba6208d696daccc2661b155e31da8581d01d7f4159c2e76186b28261db45cfdc9bdd6a453c275361b7bc346ea2596288c95494e8070d8813f8a93dde807421383d3808f959b8677cf9c2d30f7f6f7a21b0ea593c2dc406b7b27f61fd386d486d4b600b8ce79e33a45db09e6715bc33662a600adb6f5cec93581f1bad1d756ec24373af7f9228fdfe79636f2e1dc3736f40817382e}
\pessHexLine{e058771b358da1e7a2e39d0323a56eb7349ce51cf048d9515aac77132d1df0964a7654ce1b2332eb90774c19a8ccbda029f50ebfd8217030b51d86be68f4ff10fe58abe9f8efa1daeb80319d1b95ec8500275f1204d1ca063bfef3a342d98df16db13a0cff3c1e193e02fe3d9de4bf7044a4de243fd82f577986a4b327bd61bf52e79331b5f549fffa0606a535f777b72d03b7f3d53df75933bc0c1ee2a8ab5e}
\pessHexLine{89fb54d34b5fcade0166a0505bdc072c2c6ced9abd7a8639df017fbf312f07b57b7f30a3afb93d3eba5b68c0f10b051bdb335c1f9a8e1c173c1755edefb006c7c80793472717e403830dd4e9adbf6b446911e749dcfd0233f05247757796bd2365630fc29b9797e1d8a083fad551cdf0d4b35e022ea7e5201e8ba23aa28956b308b81da9d8e3d1cfcb55c3c36c6faceee60f97ab11ef58e4b167e09c7eec6867}
\pessHexLine{59456a4f8df486b3ef5128274ddddfd9f1dc539dcce67e1fffdc5603865acb295abb50dfa1f6494fed93496a7b135b5d8ffb6abbdba338f2af30f481e68d95bb21ee39a6e10c85bae788e8c1e2e3c722cb695474060bbec2e07c988602e9ac2e8d963d35ecf3872983ae8199d73bf7f0105d86e7609ea2cc360e16a81d168383eb64273e755daa772936b5710629bdc5a6ca8ce6bd6b5134f15b4fa5518af607}
\pessHexLine{95e1fc813c7b9d34daef78c2a9e5bab5709f2e702f24a43df63e3c642c20bc3958ea48cc027a8dd7fcecb8242e2098eccff56ec28bd020cc4fff62b3e80ff8edd0df61b188befc760fab45fc39d2b27f85835fbb36eb9fc8e2788a82025834f59bd6ba91a2596ffc3b8ae126bb3cb8110d2f70e1dff48d568d410aec8c3217414f47da2151e6783e1d69ee9cc5cbce75a14d450d2a7db2fdec6c313e8ed3ce33}
\pessHexLine{230c5ab377d8d699301bf6d5f02c3bec3758b15d1536d5c69b16ae1ea1be8eeb6a5b464311b5cf17d19bbfafa8fe19bc96024381ba375a5363adffad98f865b9a45545304896b6fe2d5b6e4b61537ae9f46a61b7a7c274700a97a454d4657cbf2927383dee783b353bd1a3f93f504b0304140000000800000021003a247b50860300008d0800003d000000757073747265616d2f5175616e74756d416c672f43}
\pessHexLine{6f72652f426173652f436c6173736963616c2f4f7261636c652f5369676e61747572652e6c65616e9555cd6ee33610beeb29a6d8436320561639f4e09beb75d0009b64db047b297aa0a9b134054dcafc71e23e401fa0973e50dfa44fd221a548941363d143008b437e33f37ddf4caee6c5cab4474b75e3e142cee0fae3f50ff073a8f0338ab684a55290820e2c3ab407accae21754281c561074851696ad900d}
\pessHexLine{c275f9111449d40e4138a8d0494b1bbe451a3cc7b7a4103edfaed6f78febb25806df18eb16432e7842b12be65745b133555058146dd8301ed0ae35d6f33da17dd82d555dae8cc5f247aea05c29e11c49a1caaf42053c7972277ca368537e125e9437a4fdb1c5f28b35d5997b1cda880d29f2c7fcf71de7b8095a7a329a736be76d481fae28aee6df151f6028032245cc01f7ecd16e8544074257dd676bd18bfe}
\pessHexLine{ddf2ed4d26e885af47aac44190121be66b1fd012ba4b302dda8814ff5889a03cb846b41c2ab6a4c923345455a8e78e73204861f99d4dd735273df09131b622fe4057c22d0b3a2d0a884b2d1cb6c24600cfd91ca58012cf97e042db2a62358d5647f006f005654894c02de7276ebeab00ba0ac8154283903e7084741b7cc784038d07aeccb189a46740510b76c8e6c861e82ab4c7d4f7b14c76d06287ae8d048d}
\pessHexLine{1688c4cfe1417357a7d47fefbac723b197f04c6cb658c0495b257082de0b9daac1e2a8e6831552e123d54c5a0c3c3768b10088b9d72fdc5a6482e5aa19347612a9db2167a53ff8ab972ee500ae3dd6b48027f6600ff109b9789bc89f9b678d83525dfd13bd12c66a389902adf7cc311b35926b711fc8beeab435967182f6a4eb7700c713ae85aae8b8f59eb1f3af31699feda6b31bfbd191f3a87d27f825132e}
\pessHexLine{241bde5134ae6fac0975c346542aaaed8d153572795be650cba1849f92671efd9ba69e9af767a377fb89cd3d103bba97521abda53a74d4f679d2fd7e0770a2d75f59fa3eef433f6869ba46976ea65277feeca093b91fd3f545aff3bf7ffe05ab74d4a37ea58e967c74df803b76cf04993dfb6de8fbce343c542c05eec8f788719ca40c36d10d66cb29c84de065eea70c7d54bc10def3120f7ce357e2c52718ea}
\pessHexLine{b7b30352beeba7ff89910b950fffb907e32a881ea94e263c4d40dc37fd4a899b6ba03ab770b73cde5f08b7d34579e1868db0385bd66cb22deef1c54fd763b4d8616a0a61535dade22e7e37cc807a152aeb690117fb7e950c659449bb59126f3ccc278b230c0359e965e6da0438ebfe850e5701bedcdde40f72bc7ffece23b94d73ac595120b7795eb918cd96fa7f504b03041400000008000000210021a11a83}
\pessHexLine{9b030000a608000032000000757073747265616d2f5175616e74756d416c672f436f72652f426173652f436c6173736963616c2f56616c75652e6c65616ead55c16e1b3710bdef574cd18b844aebc0871e7c530c170810b86d6c24b72214395a11e0925b922b5b50732bfa0105fa83f9923e92bbd22a72901eea83ac5dbe79f3e6cd0c75b5ac6e5db7f7bad9469ac9395dbfbafe917eed15bf65d1d5b43286f2}
\pessHexLine{6120cf81fd8e555dbd63c322b0a2de2af6b4ea84dc325dd7afc868c9363089408a83f47a0d94b61471bed186e9ed9bdbbbfb87bbba5af571eb7cb839e6a247166db5bcaaaad6a9de705575fd1a7ca4dbcef9089cb0b16f57a6a96f9de7fa3514d42b295d6fa3b64dfdb0151d82ae96df55dfd37b617a0e29b33422042d85a1109d170d208f10b34b0092c27b8d0a14776c552067cd1e1f239442e20c35bd89a4}
\pessHexLine{1cf8ac8b1450bc8c24c88aa8775c691ba2ef65d48833c2363d0217d478a825b048142da4e4101678241123cc42b474215274f8d60ab8838f24b2daf4b650b96c5a189442c3cf1d7b918f14a3a8f23d90b00afcb147819d111276f333cb3e1d563dc2e356070aa23d15ab6d29976d4cd56e521eed496e5de05309756e854560407bf9ccfea3d54bba77adb6c8ed53179084ad740aed08433a45eb7deebe342e4d}
\pessHexLine{cc17ce56d5dd8efd1e6e0c2ec2a28d7e4eadc3c47d2c993e66c9cf0b0a8ef87754ba7cd22a6e317d413796150ecaff0a23aa550ffb7babe3f2f8b4c6c38e13f922fb9532a8e1cde02fa6bb151817a503a649c62aee73e7e95d21c9716c8ceed0a7a5ecb10853d1e88367f2e26962401aa69b626e19e93e14610bcaf1450bd26ba5e39e3aefdc26d09a8db34d9a0c2322ba15a00bd6cab17dd084c68cab61559a}
\pessHexLine{3c68c9034f37541ca3cf7ffd4d8fa8809eb6ecb922fa236706a000ebf4945fc31b9aed86e8d7ce99f909b41e301b0d34d3011254ea76927b439ffffce7874fa7d89fd2b29d00a0416cfa2b64b37a609962460501dc698f41732f22481b8e23657e9fea391737ab735c3e9e0f059631f8e0bca2431991916f2a72764dbf513e9e5f8a3c2329a022d2a5bb4e3d7c35c3d8f7ff92e4926c92c9756977ef9d85e19d}
\pessHexLine{d81b27d4b1af9f26e5171c0d9069ec836b5f8c3dba5028c6c86f70622ed390d1c1f02696df8229e746fb709aab8499d32c3076431ddfe6a04b1b46e613f17c1837ace7fbb29dc86a9b93cd075cbe2ddb89828173323143441a9992698899163a4d31e0475496208575365dc8e3fa1f860dfef0cda64f812ff4fe82f90c7fdcd4ff3def94f432e578b3dda68be917a7e1f061a3d9a8f3bcdae625de3f8a66bc2d}
\pessHexLine{46ff9f693f55730a9e4f7d7f21cf045955157e975ef8a9f917504b030414000000080000002100b8e44d62f40500001b17000033000000757073747265616d2f5175616e74756d416c672f436f72652f426173652f436f6e74726f6c2f4f70657261746f722e6c65616ed558cd6edb4610beef534cd18b14488cad430f065cd4b1dd3440dc1fdbeac5109415391257e59fc9a56bc1c8a52d8aa4a7a24f50f425}
\pessHexLine{8af8d807c843f8493afb438aa248c9861134f5412677676667be6f6676a4a77d7618278b54cc7c091db70b839dc167f05deee14be489030741007a338314334cafd073d82906c833f4208f3c4ce120e1ae8f30707620102e461902cfc0c3cc4dc584a4440492f6a7224078f9e2f0f8ebb363871de4d28fd36caf3c0bce9187acff94b130f6f20019136112a792047824f3f02098392f222159924fe81858df3d}
\pessHexLine{8c53749e9163ce732ed11992304f1785194e916c175e357ec2a51f8889f3329e09d739beccc5957384d38cd5f68fb8e40ebda4e2da7916c4ee0f8c3ded7fc23e851394dca3cdfe344504378e641a0781464e9f0771822997040463e7be96c8649abb52d083014e6460002144138c3c88a380f422703195622ac858486e207d0897074b8b0efbd65f647a2d09b88b21468402192022e33c7589a5288a253767f1}
\pessHexLine{94de3d8fac659870b280740a39f0ead038ad617ae5688232d40e3216f11033621fabc85a28bfb17e90541cb97198e4924f288a52f98aa742afdc9cc219ecc129ce4426317dadc0ebd3aba0ecba16d10c26b1f4815f6306f114386497b9f236d478c3448181808a1c1e6044ce2436553366601672e100399ea4242211020c434e30e803c6c6ce38c4706c59799ec6790237efdfc1fb5b72ec7c91e093d70ce8ef}
\pessHexLine{e24b11497a85f7ef46707184aef05408c79766a1dcbdadefde8eb47e07c91ed9bd7bfb33ad75a17342ef2671d4b2daf9e5a7ae11f5f51edcbd7963259c15f7ac2cec69692b616302c26393eaad5285bd7d028fb4d31fe1c28ad541188be9b457d8c868798c97634ad2f979caa32c89331c019740aedefdf6d7aaa9025e9e24c1a2b4b1a23bcef289417f7946b1320ef360ac49ede900fd93061922dec88c581b}
\pessHexLine{b975563503a7d449144c8a8633f36c411fd26e2d81e17403c85ae12b114ca818ab0a04bd56814602ce8af32b2ce03577e5d6a44418c2d0495255e572612ac5e2a97a5ca529d43b0c35c0986a494163eaac6fa358168e2912d3013d9c16ceb463d68ed7da2255f83e45194f6db677ee0fa6a5a69552c2a4cbd817171975e51133fcbb318e1fe1be39b1b374ae49f0acdbe02e2deeaf327f9f74a12448a7c13289}
\pessHexLine{15facbdb425f29706317aaad123a94344a853aeaf73cc855a456ec3e69ddb1b2cdaa4dae1a1645e99dd1dc87ba1b742145add1624023c26e5bb44582ac87db7d64b8ebce740ad3aaa4bcc2966184ad31d8311380123d8cc3b0cca926171e206a4f9928968f049fc5115dd99d3afdf5c8875417b5a657c7d0f4de0f816447c09c765ae12b33485b59e3b6105c8b0994dda27e28cb84b34bc935a74f955076bdb2}
\pessHexLine{d3987664c51990d2a094d709a79506dadcc008ee9a8d1d5691da291bb2ebf36886d5c6ff60864a073a74724ff94cd0cdd5e35c3deec378f5ce5c39c0b0a7e686c962ecd2a49a81bf64b24486f6fff9bb22a2bd5074ce9b10d21e91bcea957051d8eb156abd7ad7193d54a1bca5d5dd5c46b06660b43577d76fee86343649ba2d95b7f4f907a4e7e66b7d4b39ac5cf7a634b75cf78f1ece36a5d78a640fee7efd}
\pessHexLine{bd31cfd520a6ecf89cb2cad75b99058ea09fe6115c993be073d85a1056f4c9b22eeea9d25d1d1c97776c67b7ce3605f247cb15ab8107209ff15a1ac37a61593c57367fae9aafb5a2180c16c31286b255369cfba46d6735243a6cb7e2a3fa53cc55586965d8762f3d3f6e481587eaaf323a1a2d53956b356c80a0ffc35a0368912c12cde647af3993a8258cccc87ae07934894e05b9887d4fd057d34ce8a65ad4}
\pessHexLine{4c31a4aa6f173ca2e0121a4a85ac106238aa8fac95afd81f6480a82f6e192096e3eefd9b8c75617b43dc60a19c862d34f51efbf14d06ffa799e0c1038dbee74d81b6cc681b0db0761acd65ffdff1687faa68984bc8c472166964e6e149b0a4b164c4b4e2f9e6a94749173e3ad9220c1da91a6831c4b0f53e58fc6c511978ec19a3763644f491f3513a68d6efdefef9784eaa85d9584975aa2a4ecc9b9d501a6a}
\pessHexLine{b0f0e76aaa587a5dc655d037efde93bac204918791a73f36fe64a984fe05504b0304140000000800000021008188f9e5230300002d07000033000000757073747265616d2f5175616e74756d416c672f436f72652f426173652f44657074682f4576656e74436f756e742e6c65616ea5544d8f133910bdfb57d48ac32652c60373d8c3a0410ab3592d12203e4f08b51cbb92b6e4b67bfc314c03fbdff7b5bb27}
\pessHexLine{041804abcd2189bbaadeab57f5dca727e232f443b4fb36d3422fe9ecfed91ff4b2187ecaaa97b4768e6a3051e4c4f19a8d14afd8b14a6ca878c391d6bdd22dd399bc4fce6af6894925329c74b45b64594f19f19d754c4f9f5c6e9ebfde48b12eb90d319d1fb8e80dab4e9c9c0ad105531c0b61bb3ec44c0a2dbc2ccae7d2addd5e5e86c8f231e8e59fdce7566e6efaf8d3d4b5d6a1f86cfd5ebee2144ad4fc22}
\pessHexLine{0427c4e9c96fe21ebdf536135fb3cfa443ca6453ed58ab68ac57cee681c2ae3e4aaa636250724a36f8dfd35cd657b4c721b7942ca44374e688b44cc1a36cf059e96cf551ada43700e4ab3211e8e035470fe6909513136cd0bac4c888a41520b52b68683f72c68132461d226da3f2ba7d48906002987d8000836abb1b48895e458c851d611b684039ea15bafc60f1352aaa745536b64d099bc4f447120431bf8e}
\pessHexLine{3a3550492c728bb16ca3357bec770775d4c7703d65aa4ca95511cb868c1c834b04b35828fb088636c0124752645db3c72813acc3c72bab3bad2bc56a4ea6c57ce990ea1631f31b0cd30db5ff3aa844619b95f56860174377d7aa2481d471d729d8d6e64bc0357cd5d4f2d10bcdb86dfa04f36156e7b4b9615d32ea9e8d0ffe1184cfe20b1a320eadd2e2d6537253b75631964b3aaf55873c394ad85c43cb6257}
\pessHexLine{3c3574f188160f80f45c65641f815fd44210fea8767207ea8fdd2c1396e13887397e0cb99455def9056d07805b6f8a1ed51db38e9640ec33dc3342c79dab279531d00361c255a377dff7b5fa412bef2b46e22b72bccbd3bba4fe7df2f774c0efc5a3596f050f1e9bbd83a101c88a9e15976de25cf534ca98d58cb6ba859b18e7cbf1bf49279c5fe7b51e771376df0633d4af4a3539763ed7bcf99e3838b6f969}
\pessHexLine{b2c56d539927fb7f93fd4b2a66806f65f8d415b79a1168f4a1ac8fc68b314666965b65866fd8bc8861f40eba6e286585b76ecadc4f7fd1d078f80f7d7d8579d7940fcd7d1d4aa55bdd72be9f7330d27da407f3691ae25fd68f35486fa6305c3d5da14a3d5dc2b9e7fa6429047b73f72be95f504b0304140000000800000021003120c64cc10d0000c93000002d000000757073747265616d2f5175616e74756d}
\pessHexLine{416c672f436f72652f426173652f44657074682f457870722e6c65616eb55adb8e1bc7117defafa8280f216992cb958d04d8858c6c2c3916a0f52592900741d81992cde54873a1a767b42214038e1104ce6382e43d08827cd87e494e55f7dc87975d2736b42467baab6aaa4e559de9ee9389fa2cd96cd3e07a9dd16031a487b387bfa46ff2a57ea6fdcd942ec290e4a6a1541b9dbed3cba9fa9d0eb56ff492f2}
\pessHexLine{78a953bad8f88bb5a687d31985c142c746936f68a9cd220de61815c494e1fe2a08353d7bfad9932f9f3f99aa8b3c5b27a9392b75d10bed476a72a254942cf3502b15449b24cd30c08fb33cba08afa74fe320539b7c0e35e4ee5efad93a0ce653dcd6f3d49ffe364df2cdf4b15e9903037f135c7fb5d1a99fc18ae9e7417c97e1560926199d1da3ebab147eda2d62c7ecc77ee6f3886cbbd1d3afd364a9d4c9e4}
\pessHexLine{67eae7f47992467e488b205de4413659070622b7a4df6f10231324b1a19b205bd3223119f9f112b1d8e0a77ee787b96857ca7bcc979e6006bdf42830e493d9c699bfc860c70212b234c7f704a14b356297a418e114d2cd3ae11867496468e1a750ed2bb38de6093fc408362479bad04047908d6899fa3731add2248284d09feb90f881c883de010f81ee5453395f8698b18af53b602bf2b3149832c329d1d38c}
\pessHexLine{a2204d61bfe0c9ac7d88495635c31a863bb79ca960a9e32cc8b6638c64851351110299fc086332fadb9c47c0a5ecac8d9ffab81bd2200396937408b1088c0958ea580531ec329a85415d962622691e268bb77c6d15bcc7cf546f74261368e00519075d7bc3b1c8f76364c45263985a053047d306b185d1fc2c22c74c957a812774c3cafb6fb5de18628f994c6fdc58ce359fae759c07b19b422b3f0ac2adf264}
\pessHexLine{d8190143b0358f33bafdf3dfa8117918b6869bb335ac124121bc065fff9ef193c185cecd1a29eee4bd29f0229ecee12c32f91ccfc8ae4c689e34a0467075722321f6170ba866676d15323efe85a9cb48f5224f19bc16bb71427efe3e08031ff062e141ec8b3f23949e3c85ff191f5bb5d4ecc4f89a10443b609d844ba8dd9297ae42606cad6380911153c20368f60cb2cda35047113f37e2b20881eaa5f2967a}
\pessHexLine{01c47827763ac73ecf44b27101645150ebe761461e1c6ef1e6214c41bc0836a872c844c812982a64fcc44665bdddc037dac07bdeed8fdfd39b31454916bcd334b08e1d7ab40ce0872cdc32026e92ba1f5107748a04cf44ffc8f8911e49728e3169b5d2293b2189c32dd7db355c5ee058d5e0cb8f33074e2c8a509a62546e73a6d4883cae164fa04fc23b1a8518e6a7a3d11986927f7d9dea6b809803cf4fc479}
\pessHexLine{44375ada86e7a3e85cc700da4b01d8a5a788cd4504639486e532908784ea483c89ef511227c192bc4b0f587bde9f7f1052b75c700561632a128ae073b3f0436da31d7be35a6e954963f2489e16e24ce6a3bc4adad84c447343ceb512ca06d973790e1c54698e18e3593900410a79f364096cae51c9afd7a82c0b24d135fa23d10b4e9cc096a92cc9fc707293a46f01717f89284dd9db52926bee8efcf7934d98}
\pessHexLine{9bd188122e7cdeed9ffee19dd56b53dd19f003ec9ce719ac28eb557d40e6bfb5f8230f92bdf386d3222017380d4ac79de39125664dd7dd7eff77cef37e136a8e3376246c3aaffcc65e84cc3eef89c35a6e025740eb81a736a84895a7a40ef2b449e16777cbb0010d654d555c70586eacf30cfe5173101686f479ad58baf113e99318151bf4b9c85537cd7e85bf522e303a8207608d0757a4dbc745ecd01717b9}
\pessHexLine{f1c426fb18a3918cb01d17b14c756811cfd9804435196ccf03b316f60436e3591192655c186ab8b0ec2ab38d00bee1b2e552cee8989d406e364bf74eadcba52c5222655db294efcd3ca9cdd222d107acad6102b89aac11e0b51f486845ae64b94a1628cc2917515b27f1104e88a84293e0ea1b1a3d15f666b49443a5625428036aa86b0c4ea964a363642d3e96542744cc6d26f47c0f07e9611d156b68900e3c}
\pessHexLine{802a384693371ca00ab4932aa8365538e94bbb311dc30e54c50eda8c805a8c405aa14f5ed9c1bd493192134fd9463f2538bee090b61f0171559f1fbc446d7e01870ce1449d6aa4253b9b534b479b6c4b83e2b987857fceadf9014a0cc28e665c38d88832a23fc0574ece0577bec816f944e2c93e2d49d67c2b686b46c8e3bf5e298bbd6bd9207791a113fcbcb7f29c9117ea55e601a321a885d5e0c94b4a2510}
\pessHexLine{81a2010fb36f2f905aa33d85fcaf5d084f2cd16b9737a7464a4b4bbc9b7050836571020991c81da39252dc194823e915606770309662179e96cb7f012e78f51ad845aa97ee2eaae033be50e9aaa171501f01b5cf33e60ec3bd6638f0c1e50d72dbf34caecd0c2ce13ca32ffd6cafe8a7bdc84790a55b37a3cc38b24d9a3b8bf4ecd918cde73f63dbc09dd2099d0e3d174dfbfe69f37681bccc40651c64c2a687}
\pessHexLine{5c627ded526f10b6ddd37c224b263a8fc4ff0d0ef1ee61bd3a96d7957ae7a7813f0781fc5064ec77f4e1b2fcfaea62b9fc0c2cead2b2a7cbd7b6683e13a656271ad2d0e4cdc8bdf9956f86b5a6d2a271cad1388f98735ab7f9f13efa86d2fa449a4d9b999cab9d14ed7c1f4573048d13aec6c758da3e2ee6d8445502c1cda920b3346893d3613366f6a200600a9f3efa9466f68794a49c2f3809b9bdce950579}
\pessHexLine{c7374a256e44481f75aea576962b18779f58d48879dfbcb91d53cbedabbd038ba82cdc28a4cebf768e6da6c315feb7e191d03cfad461bd3ddb8ef9886e7ffc2bbfe0b46f176f3a16b9978ef4b6d89f05ed7df1db7ca36863b3f98abf8f32ab8394b903e4c11eb6ac4ab63c6c53e5e3615db2c30eaef1bad0876c5cbe1fb62b4d358c762ef6a21bdea34177feb0e7623aec417967d44e98ef1ad9c1f968f7d0e3}
\pessHexLine{60de99dec279e77e05f45fbfe2a586d776a9a14c882b04a4b736b533462247333a7b44e92adc29ce32a8aec0412e8c8ace545fb60e1c1486505140e19026a1563d8a38facd76b853a9c3196b3daa141e32a9a0633fcdaa0ac5ff33c34a86d763d9fc58bbcae4e8336b7ec8843af1ebb1a29f0b8a25c75b58d3d190773f8b4b0ad96b6e83551eedc2a220c874679610b3be067838aa4da6d807bb3e7f1e269047}
\pessHexLine{50c73d306958652db032aa8a8627ff698d7b876fcafad757d75c6fead4c8fda5ad12d95bdb4468b3ba758bf0f1e5add2d657dfacb29db5a44771adc41dd94a0f1ab6a3caddddb666a1bb53bb3e1cfe1d15cf5a393fdac646d1eb36ef8376ec297bd6947b14be1e33f756be7b98bdabf615361f51fdfa9cb9abfc8dee65e3fef2e7f0f8ff2e80bd98b95305bc37a72b3dd47887b1af2a8191b7e32c91cd38bb44}
\pessHexLine{2acb5bc1c2bead5859b29ecce4beed5c9e4c1feca0db1ffe48c5b71feafefdcebab312f54ce336ef29b18a3155d345e5ed5ffe5d93c3975c3c6aef5547418925d6e6b0dcee901fea43e0a9f9d66e2db8b5d6da4d5edd744b894cd3196dd56aa0588eabfabdbfa87bed995d412c57f96a4b70fc15b7e5073e4bf2ce827dbb37f6aa51e75f536e78f51a789ce29dec2ad457f868c9a92ff8dd5b999d5fe843c965}
\pessHexLine{5d5c797b7495a58fd7ccf8cf61f16e4a21df4e6aaffb5ddd456235af4768ab9edcc14e3bb1ee77bc598b2fe46395d56496eed8f786265fa1987fb4f5f7b8a92eeab51b6a11d6c2402177e04e79983ce25bf8a055eedefc6109c3d66a962b6e5d83977d651f68e28a427bffc69ea7e86e079dd99332bcf9621360ed1b556cb3da0d1eea6cf014f767762d93d7092a85af1ef376362f2a3ef9965ebea681156e59}
\pessHexLine{53555190a8f0063f992c0b042bfe748640534ca7b2c543b3765b2835219fc2d57e75e2efca347bcbfe7d040545ad90d0bd2ac7bd56aaad2a595da1bcb6757dc8a9d4f61d0dd6f8cc51a3fe69afeed29f1714b44ff798d66e91f59b6a5befe0a61e959b7a1ccda8d92064014bf5edea8d2998eae91db6e6dc66989451d9cb2e3161ca5d3ade8f76a068ed5dee0bd540771a428592da2254cb9943d26d7c34950a}
\pessHexLine{953f16297d7bad05a577eabab0694e2ab1d367c64f41d13edbe47563b6d7ae31f540ec45172cf610947ebfd0da6d30db63197685bf5a0be5d3200e4567aa777573e1c7b61c9a7592a21b3536ddc96dba57b02e4f2e28de50e8652aa8863b57d92d07d44712542d4ca2fdc6a9fbc8c301ced0b854ac6606eb10ffd203bd01a3c78d45aebdedc1c96c7083a355d909e3f6fa5553a1e50848b1753895b30934601b}
\pessHexLine{acfe2bcb41d00b87431e92f60c916e2a239aac02061e4927c69d85aca27107eb1e727184e06ac2b86f85aa25be45333af277d18b71672d694c860986fe96794637b0fd1ca4b0622fff08d606ff5677221ee35d4b4907206776b191379689b01dc5d6ca056537c924f4b7a810c59907348fb2366cfc20357c06e72621ef0bef04ff4a20f32453df3f55c5fe29f8c8bb660df23ef190e8e55b8e3b5f32e4b349ed}
\pessHexLine{62e63de4a17c90b0b4c29e40e33386a91c2d13d54339abd2ad4f819c170cf8789cab62f6e0a22a8b1595c50a1e8cf8245e6bb16cc0deba2a5f4bd9698353dbdb86e5eeadacdd94ab24aea83ff8e2c1b0fe7d787804b7814fca22668f15aa9665b55eda35edf4ff62d2c38e4925bf71747593266fec299edac9a6388fe6703830542325352e523b263455727cd452a19927d3b9ff05053f621a6bef0aa7756c76}
\pessHexLine{4c691ec7f618239086ee96eaa5aa69b332f8286485637742c60082b13d9e1027f1a4d0563baa00266dbbb672683c9dcd1c436bc331a8d3a7e2dc816c0a36b1d56601839983927dbbae82511432a82cc231937015377e555c3eb531e2817d51ba10844b4e4add98143b8f8cf0333994cb95a938ced33a3cc1a7a8e454138222079acc580ef67250ab978cb1b8aa91e31fb71fbc9b50cc0ebbd9d4599379e00c7e}
\pessHexLine{401fcbf2af9b8f99955b1ee15e9d3c21678097da3109fe593f5386dfeabf504b030414000000080000002100414bf017d1050000af1400002d000000757073747265616d2f5175616e74756d416c672f436f72652f426173652f476174652f42617369632e6c65616ed558cb6edb4614ddf32b6ed145a54464522fba30e0b45290a201dc045182746104f6881c49e30c6798e150961204088220f0b6fd84fe44}
\pessHexLine{916d3f20fe077f49ef9da1244aa41e4eb229e0073d8f7bcf39f7cee8d077c2e0bece66468cc6165a711b0eee1efc044f8a841f739645d09512dc640e86e7dc4c7812057d2e39cb7902854ab8816ec6e2318783e82e48117395736039243c8f8d18e02aa1c0e2fc50480ec70fef3f78f4f44114740b3bd6263f5ce482679ca541782708529d1492078148336d2c2e60ca1669578ea2874ad8202b069806eab3f7}
\pessHexLine{b5e1510f81454f2db33c7aa44dcaa478cd937928866cf6db10dc09bf0bbe873ebb80df841c70dcac336e9845cc4170568e3d2e87a07f0622772c0b853a5923628bcc639d66924f21653832053d41b5cefa67113c1e90966c2079de0932a3cf794c913b30903a7e197215eb44a811586646dce2785ea4f433669219480b6945467b81a904322d674aa782c91c0b3041f56d60c78847b21926e413aee062cc5d15}
\pessHexLine{66c00c07a52d0215187d1639c973cc2fb40a02c5529e633d7945271223745248a138e69f2be10931ac2cc6e2f0caefc0461989dc721301862eabc50603c327b0ae5bab0f87d02fd7b7f1f9d92ce3707804bf7bc5fa58f2842f7f5f7f785fc5b8160ea7b422cd0b4bd2c282d58419e146de54f3bdf5c47caa70e24a30d756c48cb6027e19249e537f805f923b5e091f02cb32397bce636875316cad27dad0baba}
\pessHexLine{5c4e3cf709faedfa10320e00fe10767c9c45561f6770803123c442d1af2e233d3cceda41f0cb498e9dfc22903c4dd922fda97bb82988962029bcae0809f3c392501793828023b8befc13ce3bf8b78073b845a3e7541e33949bd124c9562c571f1b355907404b6fe3e236a258c5757be5ef8f846730c3ed851a6a992c2671c45cc0493ed617cb604e498c586aea06fdd3d0e8947875ca8628d5273a2f28d416c6}
\pessHexLine{7931f8568cc346c6e197310e9b18873b19239d9d8c71e966ca318ee349dddcff35e6315cbffb1b211275ffbc2ac03e841731e68ce7033bd8e2ef5d74151fddf88cd738869e5e787366618554b88b0f62dd4427494eab5756ef6b08e1fedbd06b13852de7b3b79b62899ec079061bd063577e53f4e106f4e197a02770dbd1e36c05fef2847c5557953ddf2d89dcfce4cce113baadf8b5e215f89b3ed6962b7e6c}
\pessHexLine{a6e560ee8b8a72ce4195305655fcfa26b8d5d404ad950668ef7544d73ebb7beb9fdd8bf3bb3eb33cc70edcea595eb0279fd2a5bc640a995a3a30abd17f0d588e6eef25b7e87824b2cd41e077ac0d5ad14c2be724632d8b5439ebb276b9d1be8d6d38ad9a841d96a1b5f4cf5ef388424f9b2a41d6823cc574212e49b96a68a813a905b1f7d0dd9c3405f70b3bae2dd081fa076c1bfff09a1b4d41f894c5167e15}
\pessHexLine{caa2b9c4a39ad2da53feea074cdf1a160a2dcdd13d6f71da5eea9ae577ae99a3c19555273d329c9343a4d78aba43f432f3a93dd5c345d3625a78b3a16fdf3a415b63ba1b2edf41530f77d64ef711acf72a8e1f51f852564c4fbcf069ccf0cd604c15c1b958ab91e99a91e7df948924210fd89e836aaeee794375db65e1181439b51e250dea9e2985379f3f9596ff2d9c94f581cf9f5ef8949b5a7288e3b8f1fa}
\pessHexLine{e35ffb7cea9281151d182293d2ce8a15115b6e662e572c599ea3f797d4911cdf6b38f54dce6d245452b8b709ec2f689583f80e354134fe2f04d5869f4ff10b37fffb8f93fea5c3e3bab8a1bb711192361a2b94c3588018579697295cbbe293b11d5cd259b1d91ddcb1b81a69e182d77665eb0a7ec1e55915d675e2bab6adf9d4ff48dc8a435a11b77e8a4f09acb163addcb1e8b92b78bbecfe9a3e84c7ebdba8}
\pessHexLine{161fde43ab7690f6bd2a842be86a5ffb6ca2bd7a472c86eb57857f8bac33c5292fe4d5251591c9b8e15df1a8e9d0b95c91e199f1af93e44e16b05c5a77edfb65540b5aeac53a6d3eac7b46acde32b5784d311a85f3f1d6fa6bfebab07fc8de7a48b7bbf2b134ef447729931500ba940525b837673406b15998de5ec26c25528d75b3ea356bdde0a11b6b1d7095b81ff5ffe5d060f59f50b4f23f504b03041400}
\pessHexLine{00000800000021006f652c37760500000f0f00002d000000757073747265616d2f5175616e74756d416c672f436f72652f426173652f476174652f4d6f64656c2e6c65616eb557cb6edc3614ddeb2b6ed1cd189851022fba7011a053d7280aa471dab8ab203038d29d19a214a99094ed69916d3fa03f906dfb5bf9921e92a2a479a0718276615b0f8af7dc73cf3d977eb2282e4dbbb372b3f534abcee8fce9f9}
\pessHexLine{57f45357f373166d494ba528be7464d9b1bde3ba2c7e66c5c2714d9daed9d2b215d596e9bc7c4a4a56ac1d937054b3abac5c6195d4e4f17e2d15d3f31f2eaf5ebcba2a8b65e7b7c6ba8b2116ddb0688ac593a2684cdd292e8ab65b613f924d6bacc73aa17dd72cd5a6bc3496cb6f81a07c2e76a6f3e52bb9d1c277968b7eb100ecc77df08820df0bcfe52f5a7a61778f597f69b4b74695d72d5be18dfd28a8a3}
\pessHexLine{0f8a278b2f8a2fe94753b35a5856c2cb3b26b0deb00e28680348ae2896f1829ab00e347bb6ad65944ae2c7dc6b6a85150de3b1fc0d75f0e65714878c46291e70df6e774e564291db39cf4de132290e7547fd2a598b156a8607a6b31553658cada58e21054058d3b5e4f80ea855bffb9c569d47fca236ec481b8f7d10bf919a8308a425d32709209670e9f28b012cc2bfccd0427e85a9aace5ad615b674f89491}
\pessHexLine{83da91483149e81ad78a3758df2a514596be3e0847d2a100f762e70a681674d6b4b6a6c12ae1c921f0218be0dce8b2285e18aaa5f3526f3ae9b6f82c522e54bb152bf62189f06031a0277edb0925fd2e44b4b891161f6d19c546abe90a5be75835af256485388e56ac8cded0bdf4db1eb9c67e3538877834121a892b639784d70e9dc7134d05e12c68a927525944b84a00bed870daffa0fc81bf2ec91bd56cb0}
\pessHexLine{99ac500304e9c5eebcedaa200c0aad105549f721a3822806c4cbbe56e0cf79112a35c765a53ae86513959f77deab336210ddc42a5ed0cdaecd3b7e37884f5495e974a07f223f37d1dfbec6f731f4012e47ddee45b99a544a33d74113a8670c08fc41bde15ed895f436b7dd31fe11d700fbea2d224def46087dec6b0b1922602d5128172560d6d12753373a88bbab82de5683d2fb78439f866c22771ffef833ab}
\pessHexLine{6074b614e7063b4e7b20d51e7b8650a97f6008c130d0f04a0448ca8ca690731cb6b8a099cff50a7fcf62f0de1db381d16cc418579f959637e822b61358274b4bdc48ef1344a3078883031c71be47c284e642788ff9d361c5eb2c8837a380cb93559bb6d5b03475d535c08c3042b144d243b41141aec5366be83bf67649f00d89f1d8327e690fbb725ddb2ac97591b99c13ac138d1d599883ff16bd09f2527814}
\pessHexLine{4336a162d1f17a0739d994d723aa5932968b11fcd9a94e8dab169810871dd3b39b2b9c5289f4ee6f70303ad02cd1581ae1ab6da8e744d5c15d928156180c810b38ded09a835f0761a57047d27999d74cab33269dca130495e91ca4b1364a997b17b52e12f2b191be79cd0fad71fc26330a3b9e7efcfb1197ef68b6498a9b50de2496335953af7986049b03b145becb882201ef5b27e0035fa1192768532baa78}
\pessHexLine{6899134c48bb709440d9e204f45b58e0661bdab7a8d87ae82f8e8c1c6c712f315e8762e4d194e93f6240633e61de743e5a6fe063e8fb4f640399d3912bc4d4878a9729adc119125f07dfe06de8a287c36fe343f8b7bc2bddae69b276cc5ea8a49f44f3154e293bccd478929af4f11647557e00dd2a59e2300047a70ce6d837f5d87e18b08d18e8b90d26709bdae673988a7007f0cfe2b3ff830b704c76dd3bda}
\pessHexLine{32d33151672574187b2b5c6da10c7de061d1eb021f319f692f391c72dfd01e39e3b6ff093d1394cffeadadf6724c653fb0abfe68d50fc18918e0b6d9aa8e6b9d37b9ed3def7670b5cf4ee9a81726fef802ff05b521978fadbcd5616551a04847ae8803679a13b0e169a2fdd1371f44c773743c0864bf585406ebf1f1187d6a1bf3f05f10f891fe1603aaab244c63cf4ce3672767d2ecc484398bbccc3e69229c}
\pessHexLine{9d6038f9c887f77fc5c5f311fc87f77f279626933ddc4ececfff00504b0304140000000800000021006e2b9ae1e20900007e24000034000000757073747265616d2f5175616e74756d416c672f436f72652f426173652f476174652f4f70657261746f724e6f726d2e6c65616ebd1adb6edbc8f59d5f718abc48b6c464fdd0072f5c5436b6db05dc6cebb5dc87c09146e4489c82b7e590b2bd6e805da308dcb7}
\pessHexLine{b668fbb62f457f627f62f30ffe929e73664891a2a8288d1d20a1e8b99cfb6dcef0f9d03949d29b4c2d821c7a5e1f0e5e1cfc12fe50f8f2548ad4855118024f6ac8a496d952faae73264329b4f4a1887d99c128155e20e1c07d01a1f264ac25080dbed45ea666b84ac590e3fc5c85124ebf3af9e2e5375fb8cea8c88324d387152e3897227286cf1d274afc22948ea3a234c9725c20e2bc8846e1c2fd2a56b993}
\pessHexLine{16334403edd9932493ee3112e67e2972e98e71b1c86e4a300239e95e8c6fcadb6d6909b749c7ef441e846ae68e6211de68a5dd936f70156e97b34cb8389ba96bc7793efc85f30cbe4e6526f2248338c9224862140dc294c34c2e94ce51a2bf55e14c22d0c42ed48e33b563d5deb329280d2206319b6572a944ae0812ce2499af62a410a606ed74005781cc6449a3e34b7c121819de805826cad7e00549a255bc}
\pessHexLine{00819a9b8b22cc993a17d611bb49fa1227a648f4b5d4a459e7f4a0a2d4b084ea4f6209692850f79914e17029c2024d615ec41ed139009d809f5cc53ac7e908748ec44432ceb5d313699a25d72ac211f054e6152a6718ea3b66510f00e7fdc2cb87c86c548402649621e65982e688b35e12a5686abe536e36d3348c1c12883ec472896256889e742d601126331142c4f2323cf064ec49177e9f25c95c3bc8a231}
\pessHexLine{64ede1ab5f4ad7256968f7f4a014d0b4daaa214c3c4480428e7d90d76c28491cde388c612e3c742b8174e70cd788ab1491eb38e73858186b1baa78293245501918aa4e121da4b15046114a5ca086094c7e9558d0c4e48d61dfa9b18f2b170509bbf44cb4868cec25932856d269720828d85ca5e10d219821032521a835a991fe1c2d46c40b8392d819305dd387efff3d7eb8fb01f0710743b8a0777cdce1383c}
\pessHexLine{fcf5bf50ce9b291addb7637639ad9c92c1c6ce9446a7062ead9e328f96109763c5af5f9158b5bc04eb8e5ab2f41c271691d4189964cd95eba36b668d53494c422a7231c34055c161b1d3c8ed191cc29975d137e4cb43200db5ac3f99a3b83271f55eb7760159406f03e352d01b2186969ff771f0e12f3fc2e19103c046680db0c3fe50abb810a538c2ff24218d21ead2612bb19826dfc92c41b025de179bf11e}
\pessHexLine{014e1ca1fa115e11cf93d0b73b3e8410798db6c88261ac4e9310147a2c175b387fc15663091d3d2a3916f7688d24f92d133a51f339dc6ea4ebcd4a742316d2c3db7fdab7c7a4cf12d2a1c2ed622b353b1c911a9f467c1b64277c7f82ae82741d77508630a066effb70dc6f6a78bf7c3d7e546a2d6548d81ac9ba987d18c9c34f45b2a56c33c918aaa20f25ba3284de310ea0653c36b558871872393652ba5a20}
\pessHexLine{032a96df1698bff31b4a383efa15162394c8e65c60600cdca0105298e1ef64570e4f1a6a2999de6f307dd27f02154daa77b2b2f20f60e25baa8b48a7b73fff845c9ddfa4f20dbcfa8d8a737c839f7fba84de1cc771f2e1ed3fdecff4c3fddf410d600eca706eff2ea779bce4d60b85c6125784f81eca1c34e241c41a5f899623fb878bd97549cb4d726f6042f8f7a0d7f195a375ac0840c554a251b5a1a1e0c2}
\pessHexLine{d222a826263877a5f20017ff196494a2791cfd0a28d2f108ada65a1cf70702548093cc3c4076c5322360244ebb301003d8347a697719adf59a816a0293be9b6722d6d033433c638e438873d25fd71fd645784ee2947cd7ef0ec00d3d79988dff031c8931257b54f4ec3d4d4c66f2bc5658c67234db2159f0b2a74b1806fc1a695e12ffe99c144055dc6ef21cb9cd4d1bc825137978fbb79234c24ce9b4b1efb2}
\pessHexLine{a2ae2ea575fae81cf3ea253ed940cff008eacbebcb9ad03eebaa9d3e7b54e121056b94a1aa3f2c71edb512d7dea3272ebb243c98aca8aca58440aed5cae6d0c6870861c205fea3da7989f5371e7c07e668e8d3301d35b9e3604e2553047d21bd693b8398092b9c8da2e9bdbb5f4d5c30aa95c4d03fff8871e93475f3e434850384e21a90f0eede4de6a769bf3ccdd4248943efee69fc092549248c90086e24c0}
\pessHexLine{b367607b11503b1dd2a9a869c1f34924a3893d367d992545bac9a26fc71b4b5d96482fa0c931877a4b57039c05626262e51ae3c774026ea79ca1deddb8cd1404e335a6ebe4b10d76b0d765211fc1766f8cd6f02451744d06350158376b8981624483e44f2806728af1a71003f258b70523060a37a3aa6951059d805a536bed37d98e20e5be0d7ed2636198f9ee683bde96151cd8e69b63f7c0907f2ae779d987}
\pessHexLine{c1ca8da363a315533192dadeac09a40dfe3a79b3f903517471b45b71d3c56adb07566cb7bc73b4e2fa8c6bafa765dbb6bbbb92c34e1a26f3eee0bd93ef963bd6f8a6dce82bd3388499ccaf24b51baf12cbb6422ea9df8ba249744e13dd2cd249a47c0f6587115fecc264977287d0bbe8609dd2e2c1ead82142ef23a0d9dabd7eaceb80b13ae65d7458edd1da891f6b7f063f416d5982b96e6c0a73b026dccbcf}
\pessHexLine{6df7a388aa2c7c5e6bc652fa6575d6c6b8c8e1d6bc287bd7d4242c1bb57c0d42166c1ad5dc3e2c97b1ca1da3726a3d17dc5ee4eb14de69f6989ef852f9d4961ead9aa6c7ada6e9a65a890562abc9db1135670904d0667adc6dab0b46669e7f76c90f761bc33e3428764b2b4ddfa37d7b06ebd040d96352d73a00a6d14cf37503596dbb5b9d8f03b19410680c39b9e1673302b4952658bb68bf5cb4193a80e92e}
\pessHexLine{47187ae2853da0186c972d2fd91dfe26ffd8b4bdd105d904a7e61dab9371e51dff8f3c5747f5aed83701b69e416752c00584eab2cba15627030f6d53cd15df48367384de9e086a96df5b5d5b5497163b8548b371cf6cddbc6163d0ab84d4eb5d1808171f04816ddd02594558e3581d41b66b12b55951530775b70dd45d07a8f5845797315b109a48379d7d6b4f76d1dd96bc604c99166e61ac775c42db423221}
\pessHexLine{720f58ef55192253c9e655bb693b34d75baf63baa97a1d9787c0d89cfec67c7f45975714e9abacdd36c034b962a1d02f855c938b1fe3e8d50b08d2c58e8b63ee62fdab5dbabe06e6907efb1587ab699c5af9f9aacf57ebe6f1f552bd99a70bcfc305f52e9e09b81731134c1877209ab092d4b066c6ad103740e95ca68d53d86ba67b5cb2420ed65f2b251a9ceeb7795cf38a4e7b1e1b0895e98efb2bebb4d02b}
\pessHexLine{4344c0a853e4bcd6ce3426e1790328df2e1bbc7942535aeaa1cef6e90861f546f782546c5a55fed837b35ccaa4850e26b4ef73b039a744c6d04af8217d2a807aa37484021ca08e30e0cad8e747fb969406eb17aabc923f6b7806b69122eccd69ebcb0191a6e10db56ca8ac315f790cd34c2de9a65fc530a5cf2b9ef3971853fe4080ca1c13ea6df76759474040cc9d3a7aa9b0f59188242c95563345f70d87f5}
\pessHexLine{6f0c0c42fa8e457801a8dcc903b4af4500d39d3efb28b9e08f1fcce5f3d6bb66b725baf7de24efd81ae3bc5736c86ae1c5dc7359197f4cf7ab84c1bda6edadae46a8b7684d87aa6928ee264372fe07504b0304140000000800000021008ffaec65a10400003a0e000031000000757073747265616d2f5175616e74756d416c672f436f72652f426173652f476174652f506c6163656d656e742e6c65616ead56}
\pessHexLine{4d6fe33614bceb57bca2874605cc243ef4602040bd465a2c9066d1dd143d2c16062dd132518954492a8e11e4bf7748eacb4e9c38e8e61258e2fb9879f3863a9f240b5def8c2c368eceb294a617d35fe8cf26173782d78ce66549e1a52523ac30f72267c967510a6e454e8dca85a179cdb38da029bba05266425941dc522e6c66e40aa7a42287f76b590abaf9b8b8befd72cd9279e336dad8595f8bee04af92c9}
\pessHexLine{7992543a6f4a912475b3423e9255ad8dc339ae5c53cdcb822db411ec033a60bf7327d81f3a1765d21ee368f8ada32724bee13bdd38d6be63d71580e452156f96f95e815fc071e6a4566f062eb4724697ec532d0c77da9c02ef0e53d2862d8471722d45fe66916701c9f9e487e447ccbe2e778047956776a2b70a032f40b525a78967aee125f16a258572b495d05092cc157184c98c7b7c243c45364844675963}
\pessHexLine{8c5099f8c9127251bdd9599c2b6368a7a4365f5246cae823d4a95bf4be267ef9831a42d4060a454b319eab9c5c4062f1c46d48e6c823dd0e0109324b43eb061464baaa4b51e11da33b1414dd1429d748a3b423db78e4c848dcaca433dcec68c5adb4946db82a040b5256bc1216eb21c6ac7a25462182c409cd498188fb317adfbf78001254f0806d1003601cf0a1d7a18196de8e0e146e25609d69300223c29c}
\pessHexLine{3ac2cfc2ac68467d23293d66ba418a19dd72f79410fece623a9a75ad4781523898d276035e71d023f014b5a376fa1fa102cf1263c82538b4a839c93490656e0050976025328c7e690c7e469f861fa1d7a10e466ac1e933227c0071b7cf56474cadadf4c86d5b6b18e701b8615d47fdb0a1d59692f86f3cdd11bd4972cf8de42b98dde333a29ff689a6c7d7487e8afaf0ecb60a11f71e4ea6a16a8947029e5c71}
\pessHexLine{a92cbcf5017857512d1a868dd765d8c3389100fcd7afe20154886f9d3c72b11e273b1b6fe56c4f3211486c36c5bbf01bf6d0c7ceaec0eb289e8df81b4ab482870eb4da1f95dd5927aab8a1757bd3841371159d18eda45f35dbac62c8cbc89456fe7ce3c21c3ccede1f4e4719d6e02f257dc1ce5cbb2533a290286f22f08343782b71333eec11d28b8e593c741fbc5730bbabaab86d87296aa3f368bac768ed10}
\pessHexLine{857864b8049ac36edb256603799fbbc68ff4d65d3b699ac669dd46e9f12c68d2af46c69577c09527d6f9ab3fa7b5d155b4669fb5bd0260d7d671dfeac892d045c5c7c597833c963ecd325ac83bc734463392f455abd4d1a3236cc6aab32b32ebce9747250d80fa3ddb5bafde83fa5b04068415853c037c6e8aa677b8a3f0bd812dfb0ca7c28ea2892a9bd16fb2737566650198def25f039ab2b83d8b68e6b3b1}
\pessHexLine{e333dfd15e23237d74564aa1749ab2bef3ab4e8747ea1eba682c13d30c59c23a655a15666e8ace14ffc649f62245a3ce028fe2df36631ce135d4491577463e10a2319835ee297ffbbb8dd14db1899a8d57579c99bfb9868f82708b3dfb24786d9cdd562e63bdf7cdd3e82d0a954de5cfb63405a37849e6bda38da2ba219c6619748ccbc1a17cf2945dbe2320768218fab953845c9f5a68da23785fb1a91fa4a2}
\pessHexLine{4b1225be102e52bfc8ab9d9752f818a3ffe9aedfdd5b93d3c93f9d05b8dd1289cd96be1ee26df67f2f07fc4b9f7df7cdc779e313d0ffdec78c7ff0e2b7eb7f504b0304140000000800000021009110e9b9bd020000900600003b000000757073747265616d2f5175616e74756d416c672f436f72652f426173652f476174652f506c6163656d656e742f43616e6f6e6963616c2e6c65616ead54cb8ed33014dd}
\pessHexLine{fb2b2e62412bb5ee68162c2a1554aa829086e7cc3e72939bc6e0d8c18f6923c4b7cc167e6bbe84eb244d22340c8ca08ba8f17d9d7bce711673b631556de5bef03049a7707e76fe143e840c2f50541cd64a41137460d1a1bdc68cb38fa85038cc20e80c2dac2b911608e7fc0c944c513b04e12043975ab9a32ca9c1533c970ae1e2f566fbf672cbd93af8c258b7ec67c1158a92cd178c95260b0a19abc28efa81}
\pessHexLine{2c2b633de509ed43b9567bbe3116f90b42c05f098ffcbd122996a83deb520581fe1fe917a236c1f34bb9d7c2078b7f5bd0c5f8b6a4f533a9f7fc5d85567863195bcc1fb1c7b011da68990a05cac4a7a82a5a557869b403931379a91296b8db1362f0e633b1cad855d1fd7f4249070dee048cb83da203492ab5fd0e92d402a133c824adea625f0eb13e3565a5d0231b8aa503478aa61eb3193803da8020d8110c}
\pessHexLine{b5721545227670b5f358c674a9bd2591d26886a89816253a72018e698964bf31192abe1eb6a35ca32386e0c58efce0a87973bc98cf21e6d560340efb37ebd251b3db093ba4bfd05715b56b5f5b01804075eec9301fa54fca080896d0839bc2a49db18426c6afe2db14960ce83742de86bb0e7c60afa99ef27e466f2fde82814381641d0093a6c15ad4c4d27205b737df9bcad9033adedefca03e7872556cf315}
\pessHexLine{2ae31aa9e2dbcba01b3a47ceb3982b48668d2312fc12b3f2a02181d533b014fad6517f17b923574241571a8f22f5a4901ff9b057ca74161f93afb02c45e3e11191493f2039d53c5897c900b2adec38eb1baebaaafea06bb6825d4d1d44e3b4cbb0f375851c8f3ef27af460cd818850a1d474901642eff1b7b37a1db892b9ef6ff8bdf07a0b0cc08691043aa172524cd215987457a9fba66cef9c96902b6c9d98}
\pessHexLine{3c71c17e8a77e91aef45309867126d702d54c06805b263f37f164d413e9bfec31e53eeada0efd8f3669b5c31863a6b1e7ffe3cfc04504b0304140000000800000021005718c45741030000c20900003e000000757073747265616d2f5175616e74756d416c672f436f72652f426173652f476174652f506c6163656d656e742f436f6e737472756374696f6e2e6c65616eed554d6f1b3710bdf3574cd08b0458}
\pessHexLine{74e0430e02644411dc22801b38896f4560d0dc91c47677b925b9b685c0404e417f4b7f967f491fc9fd728cbaeda1b7588021916f66debc99e11c2fc4c636076776fb40333da7939727afe87d5bf039ab46d2ba2c295d7a72ecd9dd7021c5072e59792ea8ad0b76b46e94de339dc897541acdb567529e0af6da996ba04c4d01f75b53329dbfdd9cbdfb7826c5ba0d7bebfc72884597ac2ab13816a2b2455bb210}
\pessHexLine{4d7b0d7f64aac6ba009caa435badcb9ddc58c7f20d18c89f546079512acd15d741745005d2ff062e8e172fc40fe0df940753ef4881b42e9503e71d9020ee83aa35d2814f1d5a55d2ad714c8df526185b7b21d648ab3609fb2beb78481eea68e855181f4cad615a5d1b844bb63eaaa1dcae8d04c83ae827e90cfa896c86d02944d5fa407b75c349ba81566160e71145d225ce4babc1a95407db224c0da983175c}
\pessHexLine{41f422e5e3a2a933281a6d9dada22f14c7ab6a92c31102863dd516cc0a6e18ff22b3869d0ad609eba8d91fbc41a0858957261c086c4c2553b16a38f368009e2a1e75fed9165ccaa82d6c63a428f7823608195c0b5962629daa4ff2187348bc87b417da3ac7134d87342481cdeb5ff80e27fca9ef9d82b764b7173d88665564454b1a18ce6916ec6f5ce32cddc9cbf86b2e087f9fb56d116349ef54b8a759c76f}
\pessHexLine{d9677a9e7f27503698f57400fa1185cee1a437bb5a8516d548a1e6d21f7ce06a93bc3f7cfd3361a76e867c3d1c3dfcf12595e6ee285d524f44a646194326cc7c2e07635afd2d811193ad68997c4faa95d5e86b72bb67c78058ad5b1420cec4729535a24ebe55fed2716cfa21eb7119db4b389ee5f3940a5c6cdb8e11ad4ee9b9341fd913f59df9364fe1cde0ec0a9fd4efabd36f4c68e81d6906ab5edaa7fea2}
\pessHexLine{9339dd4f9c0c1a5ef1ef31dca468f7093836316e3fd3d81babe1fb51cabc7390f92271b72de1208d4b9cf2514bdd0f0fa6d2715078a0d218f11d06697c25fa772bcd4437092557954acfdaa4c85793d9b8eaad720b7e1f94e70665367d54b254599c2ef521d648702ec7e19119bc1a6707251f0b6eb1714d8d177158405b73c75da92b13e296d016cb0320ac1eb50dd8c2dd533a34cb7f2bfee8ee7bf9ffa7f2}
\pessHexLine{4f2ad63f7f39eae4e2713f6017fff356fd0b504b030414000000080000002100b8b0e0b96c030000670800003a000000757073747265616d2f5175616e74756d416c672f436f72652f426173652f476174652f506c6163656d656e742f446961676f6e616c2e6c65616eb555cd6e1b3710bef329a6e8452a62dad6a107152aa01a461bc049dd36b7c23028ee78c57697dc905cfd20c8b540af7982bc45ef7d94}
\pessHexLine{3c493f7257bb4a9d44cda18220809c996fbef966863a3f1357aed97b53ae234df4946617b3afe9a7b6e01b568da46555513606f21cd86fb890e267ae58052ea8b5057b5a364aaf9966f2822aa3d9062615a8e0a0bd59c1cb588ab03f988ae9e6e9d5f5f35faea558b671ed7c980fb9e805ab5a9c9d0b51bba2ad5888a65d018f4cdd381fe1a76c6ceb6555ca2be7597e0706f27b1559de564a73cd36ca5bf675}
\pessHexLine{1b5534ce8a3e4ca180ff375488f3b32fc49774bd533a526154e9acaa08076011be0172e908219af53e180d5bd887c875106239fa1b1bd9379e3b0ee41eb26840696184245c5174bfb3451f6a656c1823b76bb6a24974b2d68a2ae54bf4a5527bd746494fd1bc660de208554500a56a9fc10762da395f188bb2c2378237ecf7b8aa9b2ad7a770ea089301d03006f4021038d606c8da59cd1eac122eef4c88c696}
\pessHexLine{a223ec1af62a3a4fca1654380e645da4d2435990b5bc2564361ba61204087e7aad6cc964c05b69ed5a9bc0649e0dab6a0e98373eee4ceac7b3a4905c360d46a6eba2b0e0842ad0d555958ad5ddf54679936f5e75aace69887f4daf723adc3d5711a74e429a1fb2dd74e7ecf43a35fe8c96d44b3ff4e3d0a698db94aae03c1a5d0f9208791d5a8c17605c8be5298ef4968442fbd9c74dad488d55dd1fc4bc1fd2}
\pessHexLine{4d8ecc607a24413f365d115341f84cb69c577d4e936c94c19450bff57c9c453aad5bef193d95b99a691a7c74ffdd1f6fe82a33ddf57801d388fee840f37c4107e0b1eb9fc01d82887e30d58a7dfcf110f699fc3c97183af6535a0c9044cf54f46627c755c9d54ffbb493f7200f89e78fa8f48bf438c5bfe1270fada555566af16d9fecfd2cd978fdb2359bce6f2a2fc16641ab3d207917c9bb2d66a16a6b8b0b}
\pessHexLine{bfa55f3fd87c8c89dfdfc1a35f95cf90fc71e5479c901d8c3e6aee88258faf3a18f3f069a8192d4e82cdd23a58ba24aeb01e175097eefbda87e14aa5aef6f71a0b1428e00d409792528b51abbfffa2d0ae421c6f88025ef2ce34061fdebcf929114e33bfcc4980be561b3edae053d8337af7e7dbffa0cb7c1ce53458fc32fd1560b0b2001f0997c6fe965e3a109adc7a57c8345443d119623aed61933c101968}
\pessHexLine{4f0697274775dc1deafb90e39d106c8bfc73fa2dfe07504b030414000000080000002100a899ca98080500000b1000003d000000757073747265616d2f5175616e74756d416c672f436f72652f426173652f476174652f506c6163656d656e742f5065726d75746174696f6e2e6c65616ec5574d6fdc3610bdeb574cd143778b35fd71e8610117dd1a4651c049d3383d19c6822b8d768948a442526b2b414e05}
\pessHexLine{8ae65ea0c7f4d6f617f4defe13ff920e49494bafbb1f0d0cc4301610397cf338ef0d291d1e2467aa6ab4982f2c0cd2219c1c9d7c01dfd7195e20af184c8a02fca4018d06f51233963cc702b9c10c6a99a18649c5d305c2093b8242a4280d023790a149b59851949060693e1705c2c5b767e74f2fcf5932a9ed426933ee73c10be46572709824a5caea0293a4aa678407a2ac94b614c7a5adcb493167674a23fb}
\pessHexLine{9a18b06fb845f6ace02996286dd2867222fd68e14f5486c5de5c7e90c272ddb067a8cbda722b94dc99e68237aab6ec52cc25b7b5c67d17b473ecbca42a6742ce93e4f0e093e453889283c192a2446a40e5c0a1729bcf80128925c29c2827c9042aad4858a8a275425ad495c6f691163b0d4b578ccf0cf0d4d6bc00ab5ea224d173b2875520ac490c7923b5047623c8302320a72c891ae0127503a92aabc2179f}
\pessHexLine{fb27a58937912027a50b2ee7e42e78b11006e89f271d77979a365f029fd1be814bc05b61ac83e55545ba788e234a6917201548bc8154e8b41696724863759d5aa5132e33377dc31bc756a32fc66a5f07ea4612714565e014cebc19252fd1542e2e92c249ed7dc126abfc14aba4db20957046563754073fbce45af891373e0d8ca15fff16dea4aa9696c69e724b4f859716c65db62035f8a0b74edf03788e3cbb}
\pessHexLine{270615113511e77a5ebbd2c292173552016588cb6b3212ad5735b5691669c08076f8d515de56cae075e7f10c73987123ccf9ab5a2c6110959878451b0e0420501ec23801fa0b4fcea724e1ddbb1f61e0a398e9dc1d4bc6549ad65aa34c91792f0ddb85fffceac17ab8b39e73988f31b0b33f0bdef33c4f69fd86201a0c28cc6a2e8d4f34f07b65d407d9999273bd8964d59d1d4cd0d177db56282cd69817301d}
\pessHexLine{0e7b950cf9d7c9cea15029754bdc5ed41b75614185a3d190c9a05a3446b838df395ebd7da472dd1737fcbe7a857dc79cc61036e2d03e48b6ce0311cc3d3b7855627e6ce5b320c6432162826b851e46026e00354d59063de89993f00df09c0e365f755739d736c132d41be94b0333456748d08b88532faffae866a148cd354d5a2568a4e4eb5a4cf1d554e4f9479524606a4527a22aead241c69a7492c550eb8e}
\pessHexLine{bae75b023aeda0ee7efaa56dd36a8301232ddcd2213ba6d59b0202aa8bb9fbf9f71618b6c39dec017742be83594380e18ad9ea95070a6cdfcd6807bde1bd62c194f0f50d5cad124eddf2868c724d53862e7e3a128a06ae9e510330bcb5ce3fd7c1c11377ed9159f7b8a6ef5dcf19524829249d29744187db809733e16e8afeae7b60e56e66aaf260be8feee1d59bcc38a4641dc7ad2070da5aa97d35fbaedb72}
\pessHexLine{bbb188ea7f35439fe37413c060cfde19f63ef49ac3653db34d854e651aa35f587569eb930879da0b42bae9e67a65e7ff518b6467431defd19d9f0718913f466f925d251c0316f4d570e4daa5eb915eeed186c287426c9f75655a707ad32db94d17ee859134d8a2577762af1f79bd2ab3669ad22b78ff063cfea0939380fefe0bd4cc72fa36ba7bff87bf6f9e388aa3e87ef10377efff749c3bfe8c4e8890da8b}
\pessHexLine{e00a252c3ada05e6b69d1a413c1683c7e36b894674f2e0b4ac8bebc0aedfe96a7ddb1e8f7fe07b58cae9a58a780953aee5dd791fdcbdfb6daf1ba147cc6b19debf4ebfec441d44d5d6ebfab8581265d802440a848fe83d2508c10ff73a029260fa1ab5baeeaab22b45188c73b8e541ca0465e67f767fbefc0b504b030414000000080000002100665ad6ff74080000a71e00002f000000757073747265616d2f}
\pessHexLine{5175616e74756d416c672f436f72652f426173652f476174652f556e69746172792e6c65616eb559cd6ee3c811bef3292ac861a85d89b3e3430e033889634c368b78371b65ec1c060aa74596a4b6f9e726254b1b2c309b09063e2697bd2e9053f2044190dbbe80dfc14f92aa6efe4a4dc936263e5864b359f5d557d555d5cde723e734cd364ace1705b8c1008e3e3bfa19fc7e19e2198acc83932802fd300785}
\pessHexLine{39aa15869e33c608458e212c9310159c642258201c799f4124034c720491438879a0e49466c9040a7a3e9311c2d917a7afbefac32bcf3959168b54e52f6b5df01a45ec8c9e3b4e9c86cb081d47c659aa0a9a209262199f4473ef8b44164eb69c921ad87d7a9a2af47e45c0bccf45a1af6450091164c703a77e298a4524a7de994c50289a8d5325bc73522dd4e673952eb32d08f6176854c9b5f735aa78598842}
\pessHexLine{a689e33c1ffdc4f9297c8985084521463385481c6ac19066a844419438cedb52d9efca2118bf25f69739e695ae6779fd5eacf5c09c8181484208845292a6262964910830c6a4183ae4bd74a9021c02c90b312b161097383ccd7a8e8101998818737229b60863e82338a995fe46465324d32bd090ae2810de8edf0ee1469268d24de4445ab7b6bd5106a4ace44f4ca70a57b06dad3b869730c6b9cc0b5403ba7e}
\pessHexLine{bdc9105e1e4349e9b2e50a18535084b886fbbffea50d7d4b263d4a93208d3372c594c2b036762594d4237f6e2bfdd6d87b4a26cad90604287153114d721064513940161bc8549ace40e6205642462c4e5bf9cb37b8ced21c2795bd21ce209d192bc04d33d25812d9787a006e45f24ba217ee6f6f0fd94d1439407f3b51c39cddfff0cf341b568ebbffe15f0ee1cac9391387dc130b0852f41f006af16838ae5b}
\pessHexLine{8ba517f9fd1d8003bbb2637e81b0ab59b41d7875c0e585a4252d027244a4d75d440f13106a2a0bc533d9652b7233ada876ccb10f4496459b0b0cc03db7a372ef6e1b64175a48076c354420c9d42d0bbcae788b7d77b7db4ea85ef1f5c56371b99263d778a00e860606bd2489d3fbdbbfc3e510cee9e6123ee1d1cb9ae43e3461b817cbdd072b4ddb0078eaa734993ddbc5f569e7fec37e3e1b38564ee9fd5e43}
\pessHexLine{f2e5f4631932b21a327a9421359cc71b122fa37e4b021ad72bb02f80770c0ae0fedd3f48275b64aebb761db0a346633124d817e709ce1fbdfa76c08f0ceed16320d78a1fb42ed304fd8ef77b71b92facc674901df7c2ebe86118463dd1ebb7b3c9c51308a3d73e818b6d206d1a2fdacf067680db486cfc197517fddc722a3fdf6e77a87a9ac692fac4849a082aa6e192d37a279bb733b9e146cff6bb89f3504e}
\pessHexLine{dfb7cc8d765a3d24a14b48e75eaffd666e29f418a61b92b21064c6e29c11f470e4056972f95a8924e7ce803cd3178bc7f0a2160ba06ee0cdfd87bf55a53727e37cbcf63bc2267a26aea92656f3628cfd7699f6e56cf6cc8b33723fd14cda0a16cf014f6c53dd79f3b53ccbbc16b343189f9ec92bec8e556c0cf7a46abe60448188025d7ae4105cfebd3225e88a4bd007b81ad02f9b3396c9fc1575afda019652}
\pessHexLine{65a20bca3a46c24a59e554b792b9234b0b1954aff31f91ce9a6d93b5a6418b784d3ecea8c3805f4bdad9145ebe8c99f7b9e2ca09b36542f27d38fe39fcc26fde2077c522a33c1f0fdbeff12aa2dfc983455f19d1bdcf2f7b5593aa961ab251dff8257f2de24a3aff9ffc11a48e05f1e319d8b2f0c9e22e0f89ab79b350f5c2be542f35171f37a61eef78f3fc45c72e4e19948e86753ea8b2784398c9178762bb}
\pessHexLine{85dc482e05761250991e5a3329b72cd21b4d491548c46a4f88c14ca5312b1eeabad7f8b5e5893d1c5f3d91e21685ad4458da57d7e5216df9908363a87b027df10daab4bbce6a320bdab16a95fc165e3f2365c66ba4706f9c1c2c9249aae283b59127f94fdee56873eedf7ddf298374cf6e78f7bdb9ec563cbe3df7fa2a32d7c85bc7c48d99936334e3faa571e6d77e91fabf1d42ffb309880216b5ba236e732d}
\pessHexLine{f8fe04476d8c7cab711abff8711afa81c88d245397ac468e51445e7ead0a4a8e762d659364fedc7a3ec10557e34ed2841b4d7f30f0f24d1cd761dc15dd91c73899a1c5512bea5b74efd3d2bb4ba64a90eb681091fc06c32a54a0482da3d66df281e8f9aa96d2de26ef8e1ac2b6c7bd74564e70b77659bb71491a5bcdd0b9d78971ca0cb76684228716e86460dd795006c0a718549e679418618fe53babe97867}
\pessHexLine{43d51c6bbc5e50d31b6252f02152e5bb995c630eb842ba6ef988d245511d2b69bba0f4d4d646e5b019fb362aad5d8a59df6674c76fb82e1c6e990b95d2ff10d7bca2162299e3e18d504fdad1628cf24a223bbabd339a74b363d61cadb60e221328cff9785c44a3a9c8650e91986294ef3b96e3835ac2f69eb0bdba5eca953eb96d9daa588fd70864737676f7de6348e5add987b742764f4f3edcdbd85715d55a}
\pessHexLine{731b8dd4a7343b846658d7aa52824c56ba070d44126034b44c2ed78e4927813eff94147d56aa734cc21c041886afb0e0b4c227fda40615ed6e642ce6e8f0d168517aa055a30ce3eddd751ff5f68031c16c39f9724b5fdebd1fec9c81d10feb914daf50466dff199ec5abdbc248cc3299a551d82bc6e98440d7393ab0c164052b353e53bb879ef50339707796310b5e5bb3561930f65708cbfd77fffdf13fb0b6}
\pessHexLine{a6bc6eeef8a32c16b4a94c676714eac9251fbcaf909e523f44590464b5cebb360fc1a6b9dd61f63f6736a71b2ef59448f9dc999d44fee294f2e3bf4d1ba2db323fc2197503a6b7ab6eddba85ac3be8aac133ed9d6b9cc075dde82b13af0e053d3c98ec68321fd81a55e507376e0a1792bbc2c596e285ec6a354a8dbe46352b5d0f0693fd2bb66a1e9b56c08cdf2cf8939c42bd3423ea456931138bed2a6389c8}
\pessHexLine{8f118e7db1d844dee1c07b4485722a16f50ee044cd0df3b6bca23bf45bb3a86be0dda5a8392f190f2f53d2f1bcca7894ebc44e17a6f9e422138af91c556f03622f3170ae4db67db63924af3cfff3ca793de74c0f3ba9aae8e6d834f2eaf2d1fe34ea718959896878e0a8caa1daa1ffed7ea9e3c1f697479ef93f504b03041400000008000000210029ee51aba1020000fe05000037000000757073747265616d}
\pessHexLine{2f5175616e74756d416c672f436f72652f426173652f476174652f556e69746172792f41646a6f696e742e6c65616e95544d6f133110bdfb570ce292458adbe6c021520f21aa50a50a44124e0845deddd95d177f6c6d6fd215e2c489bfc92f61d6719a14aab4e460ad3c6fdebc7933ced998cd6ddb3b59370146450693f3c95bf8d4957883a2e530530a62d083438f6e8325670b54283c96d099121dcc5a5134}
\pessHexLine{08137e0e4a16683c82f050a22f9ccc09250d048a575221dc5ccfaf3e2caf389b75a1b1ce4f1f6ac10a8566e333c6b42d3b858cb55d4e7c20756b5d209c30a1d33355f3b975c8df9102fa32c159c53fb6e844b0ee25392b52681d9fa30bb29258b20416d4eacb8a3c97f0df15de8b80fcb39141b89eb1b3f12bf61a66e5ad9526804d557d72bb6d7a2f0ba120175e7a084e183fb033b66a6842204b3441068987}
\pessHexLine{11801634003a621e15a991e6595907a2081d5d49b34147b95beb4acf07a21e4a0bc606a8899f949b074c4d5a61483d5c59270a9aed5d87aee771844668f4b41678dc6f6af0c14666ac29ac6ebb20724af7580469cdd0ff1856e29b3475dc1b918c20a8ee02b5b595a10101b9bc1d3236489ba9448e4a0d19b64ac6f840423d0792939642a1d6825c7ca462ed5092aff76bc23bf8be80254c6181b5f401dd0f06}
\pessHexLine{f41be15d273742a1a17e28c8af8704f8fdeb272c77df198cf66322c05f7dc2228369244aa5e0986f14ebeeb333b88478317a0a7b404d2f21ef8953b4adea61d9e5a16f91e37da03b57a9e4e19179648b8010f7125a470fac08c3f03dd13c32d91a407acd50519056f859f706aeddba9f325061159e3666b4fbe7f937b6dc9b76a890bc1ac8b2f41db30fa61d6163c9143ee5169de0ec96b64b75dad045d10853}
\pessHexLine{63228c2cbb10bf1870fc228337fb1145e9293a89d1096989aa4fe84919033e1bc6b5852f275c8d9abf46a134121869d1ae75a776fd2f68e3af4c09737a456a58c335ac33ee7bad194353c6e3d40bfc03504b0304140000000800000021002eb913be1a0300004b0700003b000000757073747265616d2f5175616e74756d416c672f436f72652f426173652f476174652f556e69746172792f5065726d757461}
\pessHexLine{74696f6e2e6c65616e8d544d6f1a3110bdfb574cd50b44c14973e801890345a88a94b629494f5184ccee00aebcf6c61f0454f5d453ff667f49c7f66e5844da0489d5ee78fcfce6cd1b9f0dd8c4d43b2b576b0fbda20f17e717efe16b28f10a45cd61ac14a44507161dda0d969ccd50a1705842d0255a18d7a258235cf07350b240ed108483125d61e582b2a4064feb4ba910ae2e27d3cf3753cec6c1af8d75c3}
\pessHexLine{a7b3e01645c506678c55a60c0a19abc382f04056b5b19ef284f6a11aab159f188bfc0331e01f8547fe4d4b2fec8e35898228bf9cfc0af089d1de1ac5bfd4688537f6c5038e36b0b3c11bf616a65b5178a06015bcf0d2e8816932a010aa082a38c6aef7cb50096f49c9a8b917241f6680351dd2685e18e2e264ca16ba848570d281b742bbc891b3db35b52b02ad911e92ce0159a2f6b4857065245a8602411b42}
\pessHexLine{c7824e5e507b5624d169ecb40996160b636c293505197115c19b8445db3768093e9711391049018e7c5178ea38ed901b0425f42a8815f2d4562d2a746415ec8ad7b463af98363ad6d6f0718447f08c6d849529f2630637308419aea4f3687f468d0730eeaa9be5db268d04d592dc272b220266993eac798447e9d7e9a3302a549a03716c4ca1b0aa04e5c696cc4933bb835e177f08d38720373caec38c5f5247}
\pessHexLine{b67de845d40c1609b6e12103fa65b003969df411c8e5d1daa85d25921ade012a52fc1c862358ec08d3911be12ee39e3684bcb94e2f7351d76a779fb569b5852a282f6b2ab0390353135dabc8a04ba0eb2ff200da7fea43a8d05b4aeb7cec96212f3e2fcf810e39ffa4fd6c368edaef5e1338c989fda7a2535d7013167e5723c7ada7581e8edea7d4741e8bc8af8959039461b8db555516e5b69d14a957e4dc6e}
\pessHexLine{e9fbd934fa7b881341f312ef3fea49376fb14bca39b235602c5828d4051e0b65514609e66d719de4bd51e0cfef5f70d38895a47a85e5b2a60d7e9704f48e0dd787514a7f6a42afcb2469c3d30572b0a90975325fea86ef389b02c59a6e017c6e008e8e8f1bfbcf843316f1873901dac7d6f679364f0f26f5be1d0da389db5d3317b18676285ac7c8e59c3abcb207cdc387793c32e7825daaf8670c75991effbb}
\pessHexLine{bafe02504b030414000000080000002100e51eb7a756060000a019000037000000757073747265616d2f5175616e74756d416c672f436f72652f426173652f476174652f556e69746172792f5265696e6465782e6c65616ec558cd6e1b3710beef534cd18b14c8ebc4871e0c38a863186d0037452db73d18ae40ad28890d97dc905cdb4a51a0408102b9f5d473dfa2f73e8a9fa4c3bfd5aeb45ac9b1821ab020}
\pessHexLine{2d39ffdf0c3feee14172268b8562b3b9815ed687a3e7475fc077e5845e5052a470ca39b8450d8a6aaa6ee9244d2e29a744d309946242159c16249b53384a9f036719159a02d130a13a536c8cbb980083eb53c6295cbc3e3b7f333c4f93d3d2cca5d2c7952db8a2244f0e0e9324979392d32429ca31ea0396175219dc478429f3533e4bcfa4a2e92bf400bf09a3244fbf2da82246aa246c26e8f67e04be2286a6}
\pessHexLine{df0b66885a24c9e1c167c9e7707e4f320332a800a388d04ecb989a3b4a058c89661a32296ea9304c0a9d24677322664cccc21a2763ca351421a91ad8c46e358b018aa14b9a59392062e27227b1064c109e5446c9d460ea195a5098efca8514aee6d4164051c8098ae207cb088ffa199a42a509b369989419052181ded3ac34648cf59961b860d56719d5180229c89871f42b75a51124a71acb4debc90ad9a952}
\pessHexLine{9a08296c1041a5a6998d25496e8962eec92f9730842b38864b3a631ae3f8d566f6007fbab4709b261b75cc09cc984d51e391f4a042c3336a109b5e510ae865c00da7794e10a20de7468a3204edfd480a0a3dfaae64b784538101a137e96bbb040f1f7e87a1ffde87e304f02f48415da0f70265566287cb3e9cb4af0c51d7098c17a88f14055fc0b01c9b4541537a6ff0197598fa8618c5ee535d8e73f7cdba39}
\pessHexLine{7246eba653bdc8739fb21528d6b183dff3d260deee98990371bfed630b44acf1b481c4dd1397977c97c4b9b4f5a64c6963112011c8add9eac8af177e16c431b16e6bfbe6b8b76d2d9adf9afdde5afa31d890fee0cd317ccdf8982a538fa15705b8bee87c5eadddf607fd5a8dafeea49d25da36293642a85bd5f2da0a6387633bb025021a3361d7da3a9165a89beb5a053cac6db98a3dd3abf0b843c983aa5efc}
\pessHexLine{ed8d470db69de28af72bf54e46502c4d7594574d794865cc899fc4d95b30b231604372712ca3ce30736c4a39b57331d8da3da119c1823ea25f1e93b8350cf5dac05f4fe44eb9c24f50f20ea3e6652ef0411c1851b8b76eb86e1065fb219aee8dde40bfe158c3b0ba83eb551523e7b2ff1c40d7ea4d92503ce8ec47f761d576a4853efe018faea71c6815dc70fc2a7207b74e1f920d89f0230875611bd543ae1e}
\pessHexLine{8bc5d797d7f41e3b99de4040da844e97adb02ba0b4b1077a35987c400e4b2b8f86080a14f911cf8a8b2235f2a28023989602bcc19397e055ad17957973e8b0463255b9eb1b23368247dad3ddee79778e7739a0bd92e0ff16f76d4b5453e27463656a84cd4e86f332e3c848884016a5727ba69250e3f51161778cf6583fb7fef0db5f1b23c7350c1b3fab5fb1ed6d6355ae0f2df653e71d7d3780f6e737760e20}
\pessHexLine{6815bc08f20f7ffc09e7d6249e96f9c87647dd8370fa57f0591e1408a42ea7fd7eebec4f70d4b7662da890ed217aae1b601a44f3eb7defb9a4dbcb5ca385e6b55d4bf881af6ae8c5da31caf0bfc68942177680fa2d32cf9d2b191371b915b881e6a0cc1bcc3ee1ec3d9df8c2a7cee2a52d2442206a5cc346244a5df248471baec736581d0babac350c0839bd28464cfc6c47e1adf5186b6d4f0e591acc34fe1e}
\pessHexLine{2ff0f0d3d8271ae72baaf50b08c835a3b8f9df7f003997ae8987ba5fb74510ebece4e604195151724e27afec797ebc7e2e06d30f1ffe8e290b11d93f7711f20c2a3cf1715ab723df0c70af2bf6805b622f1819784d373b453070460635ef6fda099f87ea4126a59a2049a973bb8f207ffb267b5b465437cf73c25b495e30f118204668b5533f52b5bf04412de788a975d7634f0d2b12c88cbf20f0c5f699e020}
\pessHexLine{b1ef31ff38ca57e5f40969b31176e56daa645ebf80b72690708d407614586fcf5c3d834fcddcb0f362b9319dfbcb9ca39eabdc739555b631cfd571b123f9eca49ea2d2f93f32d0d5c03c095d7b1a78a89c86dfbd46d2d28d784f31321c4661aedb91dd14acd3af411009e4c6be64b9f94404b62dea4fc861e3c06bbbf9b4206b7f6ff3d6f0776af3e547467516b937c64ebb9dbbcd85daf5a8f1e22ab143c671}
\pessHexLine{8876906e2e1646b9af8bf7b6f9dc7df34ea33b4b62b723a897546ebb401542652eeaf8380257e3dd5161a42d99a4cb560aefcc9adcdc79bdf6362d88b7c6b224758fbb5d3852f93212de5a1937bc8a6b7f31e1a3eeb7b6965b785609434717daadab97968db794d62362b5fbfe03504b03041400000008000000210073eb594c730a0000e428000031000000757073747265616d2f5175616e74756d416c672f}
\pessHexLine{436f72652f426173652f4c61796f75742f5175616e74756d2e6c65616edd5acb6e23c715ddf7575490c55018aa67308b2ce4d0882cc9880065948c27f04260886277355976b3bb55552d0ded646718d9050892b5b70990afc8a7e84b72ebd6b31fe470a44960673090c4eeaa5bf771eeb3f8e23839ab9bade0abb52293ec88bc7af9ea17e4776dceae186d52725a96045f4a229864e28ee569f286958c4a9693}
\pessHexLine{b6ca9920a70dcdd68cbc4a5f929267ac928c5049722633c197b08a5744c1fb82978c5c5d9e5dbcfee2224d4e5bb5ae853cf16791b78c6e92e31749b2a9f3b66449d2b44ba047f8a6a9858275b452ede6b45ca567b560e967c041fa86adb8544cf4d6fe86aa75c997e9395534bd8215e9e7bc7a43ab15dbb710d6a86d0394f9eaba61822ae02fd949f1ac6e2b95242f8e7f96fc9cc056aed871ce37203eaf2b5a}
\pessHexLine{925bc32f29e9b66e954c925372cf05236bd04d5d31d2acb79267b090e7ac525c6d09ad72f3a6965cf13b463c39b083a543b88475492d40f1a0daac2e4b96295842ea02e94bf8a9d6b0552a5e65ca51e74c4e09bb6315b95fc30f4f5926392f0a265272892636ea244b2ae120f8af0d97b386559a0c6904980688c259fa05af727ec7f31684d04727b08bc9947c017860c01ae8479354d402c01faaf733c04cd0}
\pessHexLine{81dcc2b19b4f70d9af79b964422561795e835855ad8013606ec3414714f4bbe4ca9c92226ca45144925474c324f2103093243508416406bf72d2b13098f0985cc71671a6335ca15d388852a091e1c84dd32aaad0ccc7465391a580158b31a90428ab159e8f2fb5fd41ffa02a42f4a9bfed6360aa75ead56dd56cd878d63f8504e49c90d754599aa78e6d0d340a6aabd8a6813563dc1b3b5b6a41df27e4e1bbbf}
\pessHexLine{3f4f006260de6a45ce59c673ba2cd9c5add1d6dbfb3a680b512d5806988403e16f768b88d0385bd68045f30ed45e7056ea352bc1181efaab1bf64ecd89d557c9361b1aeb2a85b7e4db9215cac4207212bffd13f04cc82452825e99facf33b3c93f3832eb6331714378e076f82747768d7b434e6664b9053a99463abef21f70017c92103116b42c2daeaca35aed7791657d955660f5af347aef221036252018f8}
\pessHexLine{507b217565a2c2c410c49864d070d401da5b8011858d9a6ed7e70855c617cb7a65cec5e8e33186d63dd1018ec4673c7cffd7d816f698ebd1b896d14a3b6f9d656db3250ab0d33f4bf6007de9d50127b715fa751a1e4e8ab642477947669f9209b2881f8f22630fc380d15540b08dccc608e868b083b8d0dac177046c0c52893318ca07d18a17b056d9751026bd64183d322ac4165c91d03ce7d6f5729d4922d3}
\pessHexLine{1af4b3db455d2cf4910b764bbe1d98d5807ed4272c14a22dd643502c0b76d495c3b9fe7000c45141f0e48f64f3353ec038a6ff0826997d8a67759cc1edd3ff702f3ec5cdf8d7c86ea4b0d6893a1c348bf60158b534d16ad92ea50a2ba237a2e8f9e068c4f271082cc6e6ce183973d974c404646273f11ed5835a91155d2a74c2ffc92c314fd3baf8bcb218444bec60364ee0ad2eba8a5a10882f7586411cf105}
\pessHexLine{d9feab1aaa978ac93d02054a1f452ad8d497a6eb97916c7df7ecc93a2878a4cb7dbd68b547ba68efc7904e67c00f16cff390008f3a11f4721b426a51b26a05116797731fc6698c1c995a92b34e8c769eac192137b870be83b1008d8fcb5da07b088b61f52e3e83913f2e9f81ee217c86d5f324d9a5c70a4ae5e6a9501caaf135920dc0c463161a9ee9a611bd0d21911a87bbd0094ca72cf0ae9100a3434b06bf}
\pessHexLine{58b46c90aaa7890eeb9a5f5a41cf22650be52516f558e57311196998df1c998549748ecf7dc9ee2075753362af5a89f2e065a8163b0eacb71fc5b563e72dd28d8a0b679d6ede4cc84ef593f86c638b33d00f567318e7ac8c85a83784bd8352addc9a92a46d9a92438c042b9758621c17503d1f98c2eae24b4c62582261583b1964245f16db86f124ac4e37d096c7f5b8578081a1d343d72e7eb7f52457879a4a}
\pessHexLine{7216deaf981aaff9acb3114241f8ed08cef1a5b827373e362f745ff36c1a82f502a8cf711daad337c47b23f3ff485f13778e3fc6513b32f19c042df5729016cbbfb3405ab3eceb506db715bf6d99ae04c8928143eb96cf224df772d4b6229d598585ed4e1c29b1bd3e4435f0ecda0483c95e4c1c19a978411ea346ed18152a52d650d9eed1262c62a564d804dbba1f7c2ad30ac3e189d50b14548269f449ef7b}
\pessHexLine{259070a314e77951a41c06b6a0221ddaf4810b5e14ef53174a1169d7af9e21cfd066fd8dfcfb5f876bc6b9ce72bb3085f8a3f4fbcb4f4c3d6eb25d606feac9cd8d364fa5e4ab4ac34a77755105a66a9c647950fa094e2698d6a4ea0f104634eaf5eee2e6c218092c37e94e3e8e205a43283ef78d3c46e4f3de3c6344dd370f3ffc238c5e3a341e7ef8e794745e7789c2fbb9b352b73a08f4e72ed20f0746255d}
\pessHexLine{02326d04475dd909c11d2d5b86353ebb63d03476b4142b892e9782dd91cf90dce3cb0ced871353d40ef2e611b6f9fae17b8a5de7597e7ea847627a7aa4db159dd2c64a79ec5c462b061783a67a4c0bb27205a6cfdb8c2fcb6e5cf2e73d5e7ee246c83e4f5d1a65cc5c54440dc3f3c28c87f51b5e154c5c42f4a055a6b7e42cbbb81dbef07a8176edf81b266a12191f420dc69825cb28f475d6dc7e443c3604de}
\pessHexLine{159e35e92ba4f9043dc4d21a5874da1d708597d3fd38488131700b23f6793cecd5e6c706d52860eac141cd84399a2b23e51d78e8088d94cea8c879658ad527c8ee5bd9873fffc58805a2ee95d5069e21f49f493768b30e6d4cbeb6924643edd83fb89251181cad50dc0110d821623cadedc1a5eeba03e95959dd21a97102ef030365872951991d4ccd0f673a8b274f0c3f3688f5e9424558ad049940cfc3ef80}
\pessHexLine{95a2240b53bb2d0e90cba7bfba826ae0a643b8e1d3ee4960e9e9008f36f85f60f559b59b258498b8edea8c80f1da47f81bb30f717ebfc460e1b15e301c8edb9c199c63d82be3ed0be92582df571cd2d7262e07a068d0f788e12a48b2860a48eda59f9ec623afeee87b54ead61e3236f81e4a31b829181b67bbbdbe601a993cf73bc09dfa1c743dfd60ea99b1e1268f0a8b5d5d51e861cc458f5342147b4cb491}
\pessHexLine{fc1be66eefa087127523b82ebb9afadea050c71b3d412c07081b893c7d642f7e24ca9f383e6262e1f8507cfae66ae0ee2e704cfa819dfc61cffca74f66ea2c31ef7a80bb60306e624a1d9b1c9cf76378a1ee25d41125d513d1d1fbc4de080c393bd416d0128aed8fd022bde865d87456e1517483986d5eeae6af431f3bbc97c3d6c75c439e8c90e8f6375d16224f94deaef15c01bb46fb000d0bb5a96d54a6e6}
\pessHexLine{4cd71c35fa1ed783002d8d97a2c6d663f3378ab58f99e5ef8e7dd410c691975101b62623b5809e4ff583bedf05d61dbf410ad4c2acc3546fa6874dcfdde7f8c295bb6b9fe8c178989c04c69fc7870d6226c032b5c286cbab7075f55f1c1e41465f9893ed536899ed83b9870eb5c5417c43e3176b32d3e033fa8405186f4e5a09fdb205784f7f6666ec44ee2bd34e949d31f60eb27e7a10994486b6135547330c}
\pessHexLine{c53c0a2479fe3c42821cbbeb98928e057b763de086e1ff4c89513d36eb7df3215267f4ccd7f8e64236dc83f5eedfdfe3a62305fb8c2c92a7f8e0c0cf3a1fb587facbdf0bfddd067f34544825448963fbdd07939869aebf9492895a4aaf2e17b6775745bd3cfc5302cb5899ff01f8e9a7f5591ccd76ae1a00acbf60c71ddb202b0707d6acf6bedb113dc26f7dc1e7e43f504b03041400000008000000210073dd}
\pessHexLine{49fe01060000611300003b000000757073747265616d2f5175616e74756d416c672f436f72652f426173652f4c61796f75742f5175616e74756d2f456d62656464696e672e6c65616eb5584d6e1b3714decf295ed18d06b0c7a9175db87051d97180006ed0c6d9058140cd5012d399e198e4c8168a00010a14ed09ba29906ddb03f4023d497d923e3e9233944696e522498c44e2cffbf9def73d923e3a4cce65}
\pessHexLine{b35262be3030ca53387e72fc257cdf16fc92b326837159024d6a505c73b5e44596bce425679a17d0d60557306e58bee0709c3d8152e4bcd61c988682eb5c8929ae1235189c9f8992c3e5f3f38b17571759326ecd422a7dd2f982579c55c9e1519254b2684b9e244d3b457b20aa462a83eb586dda6a5cceb373a97876861164976c255b93f9b9ec0a03cb8d9075e237310cff536edc88f15b6616a5986697722e}
\pessHexLine{f2ece2ba154bbb4be4497274f859f2395c54084821ea3921a259c5a159ac70012b41afb4e195b67031fca9a682d7064af29724e31a78b75953b888b1d046d4b981466a61c3d790cbda3051db55fc96e5a65c912b894514357ab91158c72c798ebba71899868a351a648deb70c22881d6585de017a6357ac49a61a1b0a4b9940a9d3383dbe1d582af2067752d4d922f583dc79243296d1aceea9295adf56a9129}
\pessHexLine{79653361d07055b586d94041cee0da6108da9051aa7d8d9068e4138fd1f71f2f3d14478787807060385c21bd743b75d0d9dcd1376686c687f852e6842e82aae6485c876d06e8d8d711016873d32a1e55ea475d5936d01e388117ccbc4b00ff8cb46c556e87d6e2035a9ec2c8d80d66304d7652b85960f068c726f33494d15becabe90addd739b0a25b41c143f71dbd3dc30c5dc4773fff45dfc8a377d5111d1a}
\pessHexLine{af67e481348b1e2651a0036156c40257d2426001356ef2de2c92137e8dceee7e798f8816fcf6005cba999d8351170f4da670ea5373d33418d7ba033b49964c096659b705761cdb01394eef82fc9d230e32778822c83c6f1b81649a06b96c708b32ffe635bfc53dfc4da04bc167be4436d7512fd093883f3e66175bea2aa431ca51571b1c3c4558dd78d6d6d8355095bddeb310a84be1ca19a4187db96602eb48}
\pessHexLine{94a76830f2618e3702858c68905e7d0b12ca29556fcfaf96752eab06356b2b62b30de6a8b7ed9b31c925e2e5af3f791ef2e2bb40943ed91e5042c57551393b136fedf0923bf1cd5a4f2e38fd1aee3efc31042b10d3c35af16a82a84ee46c821f6142f887098b394cd2bb0f7fa6641e0d5a0713fccbb14d95560fe867e82413b50f0b4f4f59cfd558cde1aa9d9a55c33384b6db9e1e20b7c83660604649af0237}
\pessHexLine{22a7b6695bb7a1511fc0e4801a18c684406c6491558ddb9f354a625b35c134f5fc753b211a7e6b8241fce9d5d051a6074eaf9d1dba6d9ad28a83c4db651eb54decf015ebd199acb1646261d88b29aeb2aeaa51230b0c1a0de17734744d86e03e85fb88604154b3d2e5fd3474b4bebc39b3274738c5dcf91524e30eae706c7b4958d3e1bcdb573e64f631dab91f0d3b301a74d534eb9ab5d5996705ad5d6bd00f}
\pessHexLine{43195b0a879591cf50150e1bc7c9ccc216519f74492e502ef6ffde0a19dd2c64384abc5fbdaaaad43948ac4e969fd65fefaae43333417fbd33af5686dc5f9167d40f8d581281bb143f6207d1ee2567546416caecf63203c2e82d42eccf683b3f6bb179cef06e67fcc65d12ec99f611f437f2393e4cba2d5a8d38ef4cd34090ab4bc47e8ef5b9d697fa0b9ebb5bdab8a223f02be04bae56d105d5de696d1363fd}
\pessHexLine{cd85e4bdaf4a83677b75d78f3fe93c3eb49b0e3bafbcabd8ecfd07de3dd2cc1a716e590fdb90ed51f33797c34dd07ee01ceff91c5f6afd5b206a75bba83484e3b19472219cac2193eed7e9b7d4c2597ba085797ef906380acce90e8aa0577503af873e0e600df30969dafdfb2689047d8507a3899f6bc18f91dbef9174ab767c6d71518b0f6777aeeecd4debf16c03818739e929d873728da4fffc16169ccbf0}
\pessHexLine{5e7b80a5e138e986a3026dd9946646b15abbea7a6c952c36193dac041d09618be2b312af6969043e9dcaf8582db4ed96b9400b1b2fdef8418a9d9624d0b7daf875b853041dee9d1e5c8ffd3f3a88abb15307b110fac2939934fb62ede2b3cef4d17dd7a0341d34db18477b0d752f0977937c2b45c76a7c55dbeb7b5bf79dd9fdca624fdcf28e5b1f1db97d9e13fffefdfbb6fe3280f538bc2b206a1a6ba071d4}
\pessHexLine{70f464b55feffd6dc57f504b030414000000080000002100084e46a63b020000b104000043000000757073747265616d2f5175616e74756d416c672f436f72652f426173652f4c61796f75742f5175616e74756d2f456d62656464696e672f41646a6f696e742e6c65616eb554c18ed33010bdfb2b067169a5adbbea8143a53d94aa422b558b807242a87293696370ec608fb78d567be5cc37f2258c53277441}
\pessHexLine{082ee410259e376f66de9b643a114bd7b45e1f2a82513186d9f5ec05bc8925ae51351216c640170ce031a0bfc7528ab76850052c21da123d2c1a55540833790d46176803820a506228bcde314a5b208eefb54158df2e5777ef56522c2255ce87f9500b36a86a31990a51bb321a14a2893be6035d37ce13e394a5582fcc412e9d47f9923b906bd5ba4832c7e4aae67aa5b607f9ba41afc87991b315cff19f185e}
\pessHexLine{2942f9de6a52be958bf293d39684984e9e89e7905f816307640d9d05ec2ab02c4dd5065d280321ee421b08eb20c46d899634b509992a16ae6e0cd67cc8ec9061a0931ba4b4659a6385acaffacc3d83e2a4734529362c397e89ca24364e88c93072708f5eefdb04c553c3fa6a322d97b1817c2ca8b38b21ec61a17d113533254facaa31b0cf78a9417ecc120ed231dad9d47824b563cf0316a49d4d9a4c607522}
\pessHexLine{b409053b6eab9f96d175240c70d454f5d3a4a5c1932aa81f0a5cf64402f794d783d5a9555695b3b646efa9f76e1b583678087592d2240f600e778a1e05f0f5105cf4453a7a320874f04778389bf65bb8e339338c86b28c1ae687cc7bce1fc3a86f9b41794ffa0633547a3c68b6d68f61de110fbcf2721c1875f3f47463b881ee60f407f84fe0fc86e566e668f7ce947089e2537f840fdfbf7eebc8b6cee2d5af}
\pessHexLine{6dcaf8f47ddb78576ef84bcf125f754dff2dc9a3e6ffc5e99c3114fb28042f4477fb97ddfa01504b0304140000000800000021001d239709b0070000e51d000047000000757073747265616d2f5175616e74756d416c672f436f72652f426173652f4c61796f75742f5175616e74756d2f456d62656464696e672f436f6d706f736974696f6e2e6c65616ecd594b8fdc4410befb5714e2c018cd3ad93d701869}
\pessHexLine{232dab0d8a142540c2295a591ebb67b6c1af74b7673344911042d1720384b8e608fc0238f353e69750fdb63d9ec76e1296288ac6dd5defaaafab2b770e82d3aa5e323abf10304a4338ba7bf4097cd164e42149ea084ef21cd426074638610b9245c1972427092719346546189cd4497a41e028ba0b394d49c909241c32c25346a7788a9620707f4673020f1f9c9e3d7a721605278db8a8189f3859f094244570}
\pessHexLine{7027088a2a6b7212047533457e408bba6202cf25a5688a937c1e9d568c449fa206d1c364593522327bd15981f2325acea3c7356189a85860a813b4e33d71f82c1124faaaa42261cb20b873f041f0219c5648c4a9a05509499941d1e482d6684da296aa19d4174b8e9f39f066ca975c90028895cd83e0e9057a1bf2e492438abc1246940fe5ef9c080295d18e4b5e492a1ae45412649339ce81e717c183129089}
\pessHexLine{a06993276c0c6441d812c3c73192a9244aab8ae1513405e32c125a72a018739a915250b10c50042a1e01eab5c4800a86314a099415a494a50d15c8a1e48235292a05f83749d3aa41da728e0e282ba10c8f547ccba4201c7386b4fd697e9a70b830e0e9aa945637229962fe70a214098245c2a85a79c90b199a8266592e3dc6e60426f02811af02c0cdaa61a95ce8f00745f30a5ea225841524a3d2f0fe21cd52}
\pessHexLine{b11192ad583ba1a4bd92413f3021c7305d56e8a0346f38eaa9c22303c7d1661ff34b8ac514013ac3e47846662ab692c188962556554f967709189bdaba87a824c008cf6da5ec98ab6d0a61a2687708330eb8bc208ce07997dc936350ea467625122c91664b4ddc2252489363f21c4f67e48524d3ca46767dd465a3cf85a16167763b4c42ed77a72a075925199126d212737aba94aea7ccd687e35d2475c7fb39}
\pessHexLine{298ac4975f4c5e2016ce28e342e65b85f53bd9cf3f260c2ad813585d7da7351d8362d6330e8e0df7bed148aa851f3bf1c7680cf2be4816c499c1ed394fbfce1129ef37a52e5e8f6dd240a924b24c11c2b8e6e3be3413f7e904e20a9be508cc8c2e640669bf694c2a10283034319dcd6054e758dd72e59a8e63d525b2cb9b0215373b126329b759ea39471ce154a84d40b2303a42eb87b735477962f5fa57c506}
\pessHexLine{546cac5d639f19abab1fa1c543a1a35a7ffd8b94022d4f1b3ddb9e56316ae1207efdf397464b0300ee4e987214a074212f303d25d59c61a4f4b9d59b3fbc72f7118cd10f052962e5eaa8a89961b07af3675f86e2396b4a19e256f959391d35a20556c56880bf3f513379d38865d88fbabd39e2db82add1540577439e8cac5a5a2b25216c2785a20ea3433836196120a675c420d40091a4b3f136be56a58b9f49}
\pessHexLine{5de74b19335964b2602ee1d906bb228f385e46ec1c8bc169c8781b38ff270cce7756fdad65c06eb8d89906163a4c12ec43320427fb248f1275d895b61fa595a8885757bf7b6587852828dcc8e5c8a5aecccd35f41ec33e4be7db914e69d8dd6f9d18824173b9e995c7261dba5d4417a637c4c941b63552ff3182e51bc60904a8a6b2d595705be12307dbdf7c0c3176c7cfb15dc0ae17e1555da01e20b17350f0}
\pessHexLine{d8e3a35477bdf4a4d71281658e61695f175deb225a7e2d55474e56bee3afb15bfb06db0b2b68f5dbdf3de5e26a16e34f883bb0de9474e1940843c3b68f54f2cf3b41ab770038bd8bf184cd95a2eabe5257d868436a84ed0c0af7493bed0697b4c3a9f26e12a51b464b2cc3e8fc361cce9eb16bb11d6d48b850051b1dc0b451a8bf3af904ad1d6baef2a7547fc839d3656c1b4297daad1abc327ab99ab3eef6de}
\pessHexLine{d24fa8cf5d2f833ec3bb64a3bbac9c75447860ae962e43050406406fa5f075f274f2c9a2817e030ca3d41032f462dc3374d2be335c4df46836e0866e296f8415c19a45c70315e972aaaf752b76e1ff09612011ed8ad76e3248e8373093f58e2b149ffd2e53d51bf45177f2d27eff2bd72936f9d24f02664d9ebb198e9c96e9876aeac746dbdea7399ddd5ad76528adea1330932f3b2e33e22246e694cb6437ad}
\pessHexLine{984e55a9b93b6950abb3661987be2f1faca0412257faba2c9f3453b1ac89b9de64687dc3b8a3336fb38f3185d9727b1ffd0eceafbda8d657ceed08c0b7635c57e45a2fde7256d76a87e9be6827376c5fafdbbaeaabc829e0ab6a72c346d65629a708cd5589217f46851c10c5399909685d75ed6527d763497b7bd472ae7a6a6fbe34c3b11cecc655697a96eba8a227ee9b753113f9991d091cdf6b39aca7a33a}
\pessHexLine{81fe30fa7c4b58751e6c5047f3f5fa04bba4fa3c19967ad8923a06f96f8c9fe71a183fb78888d5474aae3a35f3ff08bc37141f6bd454c0a3c7d3bcc6ec57753dcdabf49b9d8888fc6e3e7aea8dfbf644353f2bea229be6f6b1e1e7c16cc3797b7cc3766f0af81ed04da64b4ed0fe06fdaa1cd07e4eabf1d7ea87efa5063235ccacfdf85eb0d326a99339becb3c73cc59905e24e51cb36e75f5b3d93373d46d53}
\pessHexLine{c04327cd78bccb7cfb80f0307464233a7bdb61235ee9251c02c9118eefda14681b639dadbf4dcc56af7f82b3e70d5d44b8ade01c86e4447c591496839a11aa64903435abb2587ec9a0b600c01dbecea5a4555119174b91b1faa95143563de2868634fc70683804086e8e2955d468f39166d36b3e353bc1f443d03f41cc45f1563109b661b494a071dcbd8cadbeaae5f53da19ff6a90cf3ec7aa69c77df9f7aea}
\pessHexLine{1fdb4678966fc768aeae8bae165c18740f4899a97ff6f93fb47f01504b0304140000000800000021000b785a55fb020000eb06000044000000757073747265616d2f5175616e74756d416c672f436f72652f426173652f4c61796f75742f5175616e74756d2f456d62656464696e672f446961676f6e616c2e6c65616ebd54cd6e133110befb29067149a4c62d39708814a43454a252297fe554559577779a35}
\pessHexLine{f2da8bed4db2a05e91b8f204bc05771ea54fc2d8fb97aa3f70228aa28d67fccd37df37b3fb13b634656de52af7304ac7303d983e8777558627284a0e0ba520061d587468d79871f61e150a8719543a430b8b52a439c2941f8092296a87201c64e8522b13ca921a3cc5afa44238395e1e9d7e38e26c51f9dc5837eb6bc1198a824df6192b4c562964acac12c2035994c67aca13da57c542adf8d258e487c4809f}
\pessHexLine{88da549eb7317e5450bd4cea157f53a215de58d6de16d4c77f46606c7ff2843d859752ac8c160a4c8be8c068c09846ea9479ed644a615725ae761e0bc7d87186da4b5f036e3d092ae982452fa476514a4706a49e2e671d76998b20bbce80ac59a3035ca3ad596a8a52614160c2d6901a638999f048cea5b9d02b7213ce72e980be42f70c013f574251fd3dd848f2a9a2f659229c7413e7c3754a915a7a49495f}
\pessHexLine{309bb892e8c48bc2b9aa283d11e6d14b2d0a74341fb8ab5dfbd80ab72398363a30aebc4854e8320d408cad8595f1e4ab2b820d4ad815c20c4e85bfa63353d934fcbd050b3195c23e24fb3be188711d3c9ac062d0b15780faacdd70de4c7aef15769c1b8140d27ee056a47eb0263ac2814468e7987c28c470f352c92bdf0dd9655f68542a522b3846947b69a06db26966cc803ea39eeb0c3e9219e4f09b9e7d4c}
\pessHexLine{e716579226ca8e61b4c1b8e2b32e7418dc849b6f3f60196764db82f64466b70abc922a41eb1f2e3087d7c25bb9e53d4053710cb306b8ef8bef360e8fd4689addad1191e04ea5d155a5218e27cc5fb475770bba9266b96938668df933a23587a42640da30b06643cba1aa42d381ddc0f92d6f08c2d22674e52e2827a92f53b2d781a3f926ea01603e40fcfe15b7d90f27008ede234d68b8dccdcaec01b6044b5c}
\pessHexLine{09f9fe70834e19b10021e7b4fa30ecfce3b853b8f9fef32fc85392a9151d20a81c5f0c41e5d8f8bd97b9d49fc2e61295d15b6b321e14ee5b8d00e3710b1a4481f380b5d7a7eced7470d175765fe20563a8b3f8f32f6f973f504b030414000000080000002100595094059b060000fe17000044000000757073747265616d2f5175616e74756d416c672f436f72652f426173652f4c61796f75742f5175616e74}
\pessHexLine{756d2f456d62656464696e672f4f70657261746f722e6c65616edd584b8fdc4410befb5714e23283669dec1c382c9a88cd6a23905601b2010ed1caeab17b661ad9dddeeef6ec1a940b4211dc8003d770845f00677ecafc12aa1f7e8de7a904095829d1d85dfd75557df56a3f38092e445e4a365f6818c443183f1cbf0f9f1509bda2240fe13c4dc12e2a905451b9a449183ca329258a2650f0844a38cf49bca0}
\pessHexLine{300e1f42ca62ca1505a220a12a966c8a528c83c6f5194b295c7d7c71f9f4fa320cce0bbd10529dd567c1734ab2e0e44110642229521a047931453c60592ea44639c275919da7f3f042481a3e460dc22b528a42877e2dbcccf0bc84f1f9217b2f04d752a4e1273995440b79c89ee7689d90e105959acd184d022f4cd04dc72978e4c66b7479ac99e07b37f6ccdab7a16753f0e0e49de05da80014080ed42a8e64}
\pessHexLine{e68b52b198a4a08aa92a95a6990a82e7482fad4cc3953c4f1955100b21f10dd1d4048f96cc5a008427f84c94c22d6919c2e5bda6dcee243c10fe54d0562d052ca15c335d5a2d9654961875ca7a03b5b963927e004c434c3817da1d5d02014eef8229514c01e2658526f664848d1784cf314041e508614f72668436f638c9a8c278a66d5ff99f9e9286c360492423530ceb6f5466fc9b1289d867f094e897f84e}
\pessHexLine{1432368f9dfd604571591b61dd5bb6182f0d0927de33367b3c18712e9c961dbfd8f42a50819a9d5864794a33140901edfaf005bdcf85a237559073c18d083ac6a89fd019a6ee4c5794c3a061f30c2e1b669d124ef36100f837a8093b83cf39c3a5b24671e2a1a473861e96c30d220eaa1681b309a2ae09e12ac34273df8458a830c0f463c36fa8ca2c739aac6fcba5485c7043a5a41544d1d30daa0cbc2e8deb}
\pessHexLine{9e555ab50eaef270381c7a8e6c4c926cca7007e03f7c925413c695e5c5c169daa2044f3d71c1496f0b921a1263811960702d5d9e2494ce488798c8e1ff43f40ca4b8434dd222e328eedd61bd8cd459b8c6119d70a90f69014cbcaf453fa65af4991dc3f074cba28332ebef7934b488cd76418d61b2076c6c68e1700a34c54ef5104d9b603e21be2f0d8786d15b092287b4d59cdda6a0a91102c83b78b1ae74d1}
\pessHexLine{7d8e1a2322624ae48dd9374b5d089fbb526caaa22f4a4bd40fad994991e14bffe40b4ddd0aea0e602b3a091a3186e302bdc75ab5b5206d2d43194505be7048478479dd11cee023964eb197798cf52077e28d36bd0dc732e833a30bb2b1ac7dc9f4e22a0fb5b8ca618cf51acbb86573f2c822d4266ce6dccab653a165c3ce1d6347f2a782717dc730e46742662066e03bb06dbc15c77a2145315f20a32d6b5d07}
\pessHexLine{513848dc40a734b5c87261f5dfa0cc013ae7efab73ed78ac356ee9e229f49c1ccbe1112cd665aa495bdb1af0b0bac462c699692d2d7bb9eae935898ab3fb1287339cb5889c322db14c747b53255c705711933d3dc9328f2e8a5abe5aab6b6fb34dfd4b127eb0a7170ec3ca2f4deb3a38ac8675446dde52fbab3ea44619b643aa8a19979cbe0089d9551e31fe9531684971154b11bdd7a6e16ce926d521a3ca75}
\pessHexLine{bd95a6abe0ac839d018384276bc905ab573fc3eabb6f8d56a6fa5583c2a39ea97b878b267f0ecf54b7b5e9f383d5f73f6d9e7646b50175a30dde9c8bc6bdab573fc2e56dc196219e131991eda36da5ca089e60fd2e736af798761e9927e37153985dd6bfa885fb43e3a85fad475e0bfb1099d3fc7b6b6d56a411d37484dd9c46f830b26f04a7eec7d7548a1198ffdd22aaa7d081463bb381de3a14ff3aa35984}
\pessHexLine{33c9d2a1695920cab6286b4d28e8ac162e9eb366af5104db9888bbf30ce4295ee13ceb389f9baae3ee8e7ebec1bb909db66141140e216bf5efd65dc89a01e790a13c12b34815d267d551b58f6b81424fb0deda1bc07583d28445a5f1ff6bacaf7b1a12dd77a9217581cd0a14deca51f5371cfbabc3ea82676f95f6853d854c95af99ada0b5911162c0596173194015b583115373cd83d5ebdf846473c609a641}
\pessHexLine{75a35bbdfedd20596eddd625499db3ed60fc84e0ed23a429cb60e00f1ed4b7c1d52f7fb675c8486ea20b7f420483b58c82eaeca11d6c8c275dfe45299d69ebba3a736fda9f154c38b63f2210be69b4679bbec054b75df3f9a59f1b350d5187523cffb0acd81d941baf5dbd989fc0e95af3bb2ea6b67c22f19d96d7f485ed4158758cdd57cfd3bd3178ba7ef5acfad8dbbfd4ba3c35b8c6c64995be5d29949996}
\pessHexLine{514c14ce833ec7dad2b8fcd71f36165addd3d55fb7d46c6ea6b13773903d00916d427686b69dee59fdf0eb11e96ffe98f94aeab2b599256c665a476c040beba109069f620736b1d4986eb1fce5a2db946d0a5672a39659ae1bce4c296837c6aabdde54ded801d602a87a3166b9f96a78c007ccbf01504b0304140000000800000021001483cb80cb040000680e00003c000000757073747265616d2f5175616e}
\pessHexLine{74756d416c672f436f72652f426173652f4c61796f75742f5175616e74756d2f52656c6162656c696e672e6c65616eb557cd6e1b3710beef534cd18b845aebc0871e5438a8e2da80013548db003d048140ed8e24b65c724d72650b6d4f2d0af401fa127d2c3f49873f4bae25cb4e1b043904e27266bef9e69be1f874525ca876a7f97a6361548de1ecc5d997f05d57e31c595bc24c08f01f0d6834a8b75897c5}
\pessHexLine{f7289019aca193356a98b5acda209c952f40f00aa54160066a3495e64bbac52558fabee202617e7d71f9fa87cbb2987576a3b499a658f01659534c4e8ba2517527b028da6e49fe8037add296ee3169bb6626d6e585d258be2204e59ced5467cbf86dcfe25b6637822fcbb95af3aabc6c084bcde5da59f2aa284e279f159fc3b5fc092bcbb708ad601536282da815e01d37962e136ac92d4e6a4e5f0c57920930}
\pessHexLine{3b63b13145318376b3235f7486bd77a8364caed1f894595d136b867e310bb71b5e6dfcb1610df65e80692c7ce8ba84cb2dea1da45827201c7472df2ac32d9d00937584044b4ac3c096890e81bbf258c625d62785bb537bf895cd08794da9911374571bba9aee94f09a79062aaeab8edbcc44d174c64247054db053a25fd119efcbdc5aa5a145bd529a52920a7447c1e8baa243e69097beb4925c18920b0ecaf9}
\pessHexLine{c8e98f9c48a1024de08d8392a31fad86239893485b3d905daa6ccf41ac470984e5eb777847b4e27b88aaa97145cc08b64401a3643275e4c0fd9fffb8ffc730ba2568301d021d3ffc497546420f3de13b989e6704cebcecbfd0a59489bbe53fa69340c0f5611659a8a1e6062ad5b4024913cec34463a5742f8175c7cd862db9a0783eef98adc0a6617dbe8bccd5d1cca78416e0aa23c1b872665ca39eb4de72ec}
\pessHexLine{7259baecb8b45a51a8950d43c41791ce378cec06821c30540ea0544aaef54caf87f426f2bcaf71ef2cb1e69d3d6a98a98e282ae63ad3a3bbe5764327bf42f3b33fb8ee83b81fdf24c3f3979e846018328a96d1d69f2563ffebc0bab7cff93f38ce99c463bd124581d4d30f9ae3a067c2282c8a2dd39c2d69d4fe52296ac250c6df8298c27c49b3ed60ba9072909837be95d4adcc3d2476d0b0b6a5b6da1f28bb}
\pessHexLine{0fe826e1b1e53e0958c1031cfb348fcbee319bd463be1b39bd4277aeecc36aef8bb207516693f1a049b39cc9cfaa93b0a07f78d391e1f94b88a68797478fc8d65b8d03e16f6970512f12d83a60153c0c5443556095255ad36c4b488968f780fa71867a92aa4394baf1e7baef6823bb20e619c29febf19ea983be2e83f7731850694a0777f414f5791e187a994149cafa9db73d8139f1e13c2cd4ea4abe2fa2da}
\pessHexLine{7bead25c3b105d2092fb815f718391c85c05deb035ba97dcfa12f035778f85b37a620ae689f4a9181c8438df93158f5c66d787ace5ab4f51f7263d106d5cda486ebef58396881e195efc3c13691ff04d9f988ab3c1abf7386583b9fba9281b8448943d1cf729f1bdfd69e2db9c5a8f58f0ccc14d4016a748d8830cadb16169ab89effcba7e40d217decdff4c3ca43d5800e0fe8fbfbff80f7c84e8d9c1213bfb}
\pessHexLine{37865ccd6381076b64bf44eeef5b030f843f282909a51f4fcf3e03af7ca08f534922654de2275d5efbd17fffd7ef4ff0b5779938b8bce9f896ce57021679d8c45cc342edf2a4bf6a0e1ebdb86df281684ea8772ad1f9e55f2ab92456889fb8de1f1591676311827d9480828be9e3d490717c1de18aea1a1d46853da84b849042c5bf2bbc9372eb9ec13ed4e0acd7d3603be9d790c191dbf1ff05504b03041400}
\pessHexLine{0000080000002100ff3fdc75a7060000c91c00003b000000757073747265616d2f5175616e74756d416c672f436f72652f426173652f4c61796f75742f5175616e74756d2f53656c656374696f6e2e6c65616ed5594b6f1c4510becfaf28c4c52badc7899110d9e008c738c25208c18e944364ad7a666abd1de6e5ee9e8d4711272414ae5cb820e50a7f00eef04bf02fa1fa31afdd59cf3ab209b9c4f174753d}
\pessHexLine{befabaaababdb3ed1d647929f8d95cc1563882dd3bbb9fc2b745848f91e53eecc73198450902258a0546be778c3132891114698402f67316ce1176fd3b10f3105389c024442843c10392e229285a9ff118e1f1d1c1e1939343dfdb2fd43c137252db8267c8126f7bc7f3922c2a62f4bcbc08481ff024cf84223996aa22d98fcffc834ca0ff903cf01fb3322b94efd63c27cac8e94dc4bb06be666a1ef3c0ff92}
\pessHexLine{29e63fe21486f21f6619859a92160c041bd8a0ca1cfda7dcf376b63ff23e86c30b162a0898e412c22c13114f994209b34c8024044345d89c5b57e01527783d6fdfadf02c859425249d6792eb5fa58691a580175c2a9e9e416c6381234a8d35225031725b83ed453ca14468354c01527e1a93f9bc943c64b1b179dfa426cc923c46daa19828bbda3c5c207d1398d06fdaaedee5c3314a25b87594a511ad332931}
\pessHexLine{09e2120aca3fe596fe6d7c8f6853a8e272ecbde2b4562808e719ad923e06017fe9429e892c81af781ca050db926845ae31035c4c8a50faf06c4eae711b6398a5217989208b4096526142a4d3a138b390cd4c748a9020cc6d582fa2e777ef8de13c4c334a86aff062f2c967f74e7dc33c69fdf03c83bdb1dfe291fbaf2591e72d98e02c204ebfb6c60fb222553081274c7daf39b04dce2264747ab4ff2d309c5b}
\pessHexLine{fd09a118c91347341604021770e2249f56816d352c9980a52a6cd14f6879321ac164cf0378cde9905e58b9f63aecec805dba7cf3a6a19d73fda436d06215914f53ba09a9ed3809864472e3fe172ff082e2c5d32a90086775bccfb5f096a52f4ca0836a2700721e360d75ab8a7205ab7a3fe161343a83c60d83903b492608a3c65fb0d8c2b0df64c92ccf990542123f9af079442787ab52973d4ec77125e7ed9c}
\pessHexLine{d2394b58078c69bdff3da2e24cfb9d2c35568ca2915f7bba576fe8c2d61299ec8198adc1f13bc4dc6245842a08a938d340d6556b00b0a6bafdef116b5c5d0f5923d3c6ac5d62439652bda23d4a50730cf561cb91758a87c39d772bc8156c9bf2d4d4ddc5cd9f460bd0a32235a2fe51636856386460efc13539a7eb190425a93630506833656713731c8f9c18addb32755204a623e385aa2d55ba1a8fda5b4716}
\pessHexLine{f86f52747c9c51cba3fe42492a70b5915e79cc974af743d37c6e1c675dbe36a2ece58f3f9b063048c14108cc38d0b4d8424902b5d5d0fa7138a8278c5b44c2c5d6c5bcdeffcf1fbf366db94ea2c0331aa8688aa5b1a5dde4223a60a9e605e4e6c829ddb62d243448b84356f5b9b11e09295aaea6024998d358d0dbfb8e2b6b371e3fd4aa5fcd5120ed3db2b4d81b808524677676d5b23c9da1384aa56269a895}
\pessHexLine{d0407578beba50e3d89d1c6b306934b353831ec58b74fd91b9268e8db9ff02c936a95632b8caab63649161501da51d39d7948f4ed5e89d9884eb00b75b44b6ac97932a5263a5aae15773c722d4a9e956d9d218358c8ca92a5d326d8ecf6d17974d105af661092327d59fd136952c32356cf652451891860009b71212fa8242ce79ae4b92e1d4ea443e0cdecb8ca7b74cac9aea93011e39b54dfe9b1d6b711d2d}
\pessHexLine{e5a3878b7ce6c022d19eab8e6664da9cc7cbb7bf19a1b1db74f9f677e316c6b25de75a72ee9180c4a766dd4f72d1dadccd6169e89a09d7656645bcaeb9f65f0c57a7ba950c4eab9d53abf1434be835866fa76c95c44d24b5b32d2feaba44d378bdceab4669864b492d08b294f2f56245fb986e280aa7783e35c3a7d546f3418e4295a7ef9cf06edddb34d9cdae0f33dd76cf70caa928de60d6973f5f33efeea1}
\pessHexLine{b4e7e42fb16174bafc90a29fc95ad6cff4edc33ce835cf84785e70721369c4d2955e3437c0a1671512319e1e6a0db7749feb54dbcb9f7e181a0efefe65b83956c3aacae8b6e8503085bcb95f0ff44cbb69bcdc61d79b34f223738d5cb48d6ec22e23ebdf753f777563a7424037e945a3c6b0c974227df334ac301f82721aea9bc3d53de9f3fb0f8cb423641f177b0119af9b86aa76764a6a0d7b7bbd65794ecc}
\pessHexLine{7f4a571d7d5f369ffefa733586ea6ebd0eaae50eb416b996ce77b2b352fc862cd9c348970b655ecfebf76a53299ac779fd884935594290a979eb61d94c5fd27a1597eb5e583aa770aabdfef086aaf651efab2ded8b63fb985eb3288ff47b58f57ddc59b0af1a9bb830f20d6fa7b24c92a9a570bfcea51735fd6787f61f2d2c23ec8db56ac91527aae7fa7ac63654d8a4415707f2bddc47ae4ac7b52aeb6829cf}
\pessHexLine{9b1658ca6fab9c6f98ce26912e9dee368494adf57f89a155ef5f504b030414000000080000002100154666e6e1070000bd1700002f000000757073747265616d2f5175616e74756d416c672f436f72652f426173652f4c61796f75742f51756269742e6c65616ed558cd6e24b711bef7535490cb08abe975f690c3180a2c6b770101cac26b29c84110469c6ece0c6d36d96eb2258d173e0508906b5ec0d7e409}
\pessHexLine{72cfa3ec93e4e34f77b37b66b46b2797003a689a4556d5575ffd902fe7d985ae778dd86c2dcd8a137af5c5abdfd3fbb6e4579cd5399d4b497ed150c30d6f1e789967df72c999e125b5aae40d9dd7acd8727a957f4152145c194ecc50c94dd18815a484228bf5b5909cae2e2fdebcbb7e9367e7adddeac62c7a5d74c35995cd5f6659a5cb56f22c1355ad1b0b01a66c5b9dcb4d7ea984cdea760535b4bf7aa11b}
\pessHexLine{9e7f0dc3f22bb6d3adcdafc54631db36bc3b8ac19b5fb4e18fcc6ea558e5af9965f99530367f2bd4b74c6df8c48c4ef08615561410559637f9b5dd39475ece7f93fd966e7635c0f8a15d094bd2eb335976ffdefd0eea49dd93301eab158c9a4308e8d69215bce2cad2a3b08a1b436bdd107f8222b9a37bec917a230a26337fb4c9892e2d8255e8a634c414e0ff8ec3a8074ef576679c243e95fc299c83d07507}
\pessHexLine{04dbbe24d8576a6e32a52d1592898ad6ac95766eb5e40dc083f29a2923b43aa506760bb521fdc09b2d67e529e1504685ae6a84bbec55666bad6ddd0096dcc7d83893b4ca32c52a6e40209e04269bcfe93587ea8639a1b929b4838e3f15bc761f1670cfb2482bb3654da26829caa704b342030681a042b0e652c2d61ccaed52fb9340581f28e302953b5b2eb6bcf81e0e4bc311b7399d1f047050b0f6feaec513}
\pessHexLine{6c506db542c4f47a8c28420297235f8c6ddac2518cd2c8cfbce0856e71e282de317b428f5b0e1e123923bee9f49a9db1bc225d146d2da071b53b1041af8ec6882c08c4a544cbc7bffedde9890a5e83da421576627850b4a3b25baec7869803aa96035c50da2a1f6764ee144327fb1991005cc82098788965e524a1fd40543b1e2049b69e1735309e17a2295af07988d7f9379779c6ac45696ab1fd5669a718d5}
\pessHexLine{6a6dfe8cad7f72150d7c6bf85d1aa07c6475200619cea42f6f9d6b0675d1bb9b52a0d646b86fc8db4623748afbec901cda3dca592806b0bcb4db3ccb6e607c289eb505b9ba4cd60ae9be77683e7063f0b1e115b2c357920c55bb869c580929ecce19e6c049cbce3d590db609d0c825ae326d0512b3ba9682876ad4fb957be3c24f8f352ca68aed6885af15aa2b36da2d0b89d97be9c54ec96842802b844d6615}
\pessHexLine{fa07e2135214f2319f6bd65801571a54120fc9d6f50c704fca68998bf4e87009e0b37503be3c9365d77d6066565b26df0776778ec49f93c443b57a700cabbea7c522e6c975e7fa5e204e5d9b832b5af9ef801d2513c510748a4912b724e938d1ef52d27d4e4c8c6adfe93d851eb655120cfb88debbafea53e9988866bf242f7a48f3d10969394fa542ce5c23637c0674de0c19e393c3a180bed6fa16d5178cce}
\pessHexLine{e3ca0d24438c611ae87c154eba04a81f3e15db9f000dd14c0e5b3e370e27d39d979f852a044f68e1f74e78f88ca91dff467c394b8e3c1ee054aa3726cbb82af7c23109542805214a173d8b879282bac1e2ecf2085223887bbd807ee40d527c8b9160b3cdee935e33a7dfddfbc87d758bd1411b7e97c670489a035d70316a93c97a9fa5a32e77e602973fa0c21c6f4abdccf031f8fd752b640937eddea016d889}
\pessHexLine{848be42c5b14c702c561be6eb8ab41c623d40f3b7d7724572f634ce6e1c4c29b1fe73cbf5372b5b1db2f496950a176430f8f5221c7333f84856eef6b9f2fb41ed09003d75e9de3f3ccf4ff2ec8cdab01c5e1f33bccd635d6fa0fb9ff326269047b1009061e857c10dc70fb2cf06333f27e6de936fa18789b1f047f0c8c0ba10841380dd534e030c6d4cfb3d3da3040f161caab9f90cac1c963fc3a49f083e5f0}
\pessHexLine{ca4fff7afd5645730e8c04373e381d9ba3061762431cf3f16e4899ce6cfc156876c68fd07daff8ead6e05a7147d119c9ab8a0d072f07c70e254ca8548319894ff9b0f32cf8d3b8ab4c9a5608d26a87238aad5f199c9ead5b15ef0d7bb3e4d91f6204905427c78ec6a16ea6d88555fe645dd0dfc0372cfcfb5fe43c0effa1eda08e04554bc9d79696fe06ea1df3623d400199deabe528153ab027c910f04916bb}
\pessHexLine{94483e8d9362961e9b9e3a3d640cf048ff8841cef374f9b84331f3f6091cfbd12749ece52261f712faec50e49d2174dbcbde65d98886836dcae3f6bf362d46231ae3afb90138af6ee9e0cbabba399484d37a7e5ed7aef3d9471debb6f43799efb41b6cd2ca625c26761525106f4846574a5838e983636370d533f280d78eae639ffb3d28c3e19965bc3e9c14a9d99b18489bbfee7ebb931286f98dc3ef43257c}
\pessHexLine{3618fc2255f46cf78cce7a6da3f5a07054f69e2bf63e80a3a41f85d02f368f743ba4c55aa865d07ee75743f4c76e07da75464e30889cec103c9e57ff4f019d25010932bd83a382e385697ae88b17d3738f65fa69a4f9291d8e48dfe20c46476265893b8ee90625e39efc180cc3b4e85e86e605c7556e2d9297992e65d341f0d4bd9fa1b808bb44636f0bb192e3e1d0eaf82cf42b9b784c097fc4fe10e9cbf26c}
\pessHexLine{16d7fbd7bf3cba94b64e3f0a1f6cfd49193b9c0c27b94ca66b87600f092eb5180c1c60f10a6cc27b4e9c33e39850ba870f5cde1958d0237c7c52e8315b3e0adc807f0d70817887dbfda474f7da72af2dec39a38f3fffe3002861f9945e7dfcf99f8e87cd5a0654defa07b495d8ccc13581b17778e2712fcfd2cdc4e3e9c9b8678b15243057f92b89642b2ecd740a5c61b8326f7e68c5c37fc3a03d5f1bbe4192}
\pessHexLine{a0455c7a7f3ffeed2f347bbfcf9ab0ea697684645e22d897cc4ac395adbb98850ffd0ba9fb9dfd07504b03041400000008000000210006fe5ac63a060000d912000033000000757073747265616d2f5175616e74756d416c672f436f72652f426173652f4c61796f75742f5369676e61747572652e6c65616ead584d6f1b3710bdefaf98a2874aa8b50e7ce841818b3a86831a0852e7a3a72210a8dd91c4824b}
\pessHexLine{ae975cc94210a0408ba2bd16e839d7f66ff99774f8b15caea4d84ed28bed5d7239336fdebc19fa78929dab7adbf0e5cac0a818c3c9a3936fe0455be23364750e6742805bd4d0a0c6668d659ebd44814c6309ad2cb181b39a152b8493fc11085ea0d4084c4389ba68f89c76710986d6175c203cbb3cbf78feea22cfce5ab3528d9e465bf01a59954d8eb3ac52652b30cbea764ee701af6ad518dac7a469ab33b1}
\pessHexLine{cccf5583f913f2207fc6b6aa357958cbc256464e7ffaf61f0d17f9532eafd4267fc2256bb6f42dd759763cf922fb12ae565bcd0b26406fb5c10a345f4a665a4227cbcefa270af706b50b5cb6d59c6062b204d510600449c92bc2892ba9412ddc267f1a3d4ad8ac78b1ca98045563c30ced0256189df7a67989d270c3c9002353baad6bc1e9588d35a32f506c61be0506c2c79bbdb6063acfbeb2a95c7232d700}
\pessHexLine{f71ed60d415e18eb0ba74c7359f2352f5bb254a8aa6e8d73829ee604a27e9ce1b55d32cad0cfefb9a0e04c1f11c1a92442a9c839a94cf075b105b3510958b94bb564156aa20f2609b0404fe0878054ad3405bac604b223eb20d628edc9d6e7bac365c3098d1e9c1cc8466091360d456813132cbd8a99daacc8520660cd3ef7b9a243bb8418d512bb4b0ba8852ae6c41d0e61dbb96ac995293c67261c749e0237}
\pessHexLine{995b062518d1f9484513be0e47f5cb5320fe0d8ebefdfd2fb8fdedefaf0f401603f1c01d322cd81c854dbb6174ae4dcf9a899638aa1ac03536dbd49100189bcf1b5c83e33e8c7a5e4ff7ec8e617a4aee8f6c566e3adfbbc53c8962ecc2b0cbfd79791fb5fb7eeca3b08c8d2c2d917e565c2659e8d8d165be67878be1bb9ff086988347563d281a6e66b4bd2df85ce09b2ec21217bd8dfb228497ddce8e2e973e}
\pessHexLine{dcd324562f1440b52fcdb646bbc8e5029b4ba90d9385fdaac4e2e27a7fc1059dca8765c80d95bdf001d33643f1ca48cf18f0c4d59527ebc7c57eddce6db58f36bc342b4fdef181e063c003aa9f82fb6c48db5358b4126670fa2d9cf8909e920a52d6f87242e5ca49d30a45b9235535240f967eccbb91809870b0f7d2817d71ddf2f5aebfe401712fc4e296c67997d5dce7e8f6cf5f61f462b0a34b1e7d9d687c}
\pessHexLine{4e8e5e383fbd291f62c84d2da8e82a2b39ae6cfae4e8549c1e77fab3a50cff8c056997fd9b74d406dca82ab3e9f4c26cc516c5e2b04c5d4573f75033952f5b36e49795e77ad8a79c6ac292709fb066d9ba835d1505f1091e4503be551eaee360ecc22a583c8c54c22154da16c6baee18ba1bb15eb041e3dbd5bc195255c0ed1fbf7819388251685e5ed39d34245a9156dd8e82a41219410caad230a95dcf77ea}
\pessHexLine{2b94c5c74b21098ba54741bd8c2f78ea29b8764749ec1b70d67321f6b9da4a140d1340eb029b096596b26f358a1682205b38bc223ba3c37a1dd426eff9fef6aef4bf8351efcb34218d4eb4cb9548dc9607600f14498fe9ce62c731a39e5281fb1078a77f24e879c1b49d1f955c3667cd12aea836738a31f12e1fa4da27740ca3e4ac3119e072bd6fc1f9ffe95688ba55b56f4ae0c2ccc85e304681ccb7ce1269}
\pessHexLine{18de984026fb82d178b5750ed07bf7a65908faed06e3cf39c291b2cf591d466c3f9435e89ea5e590e7683735d82a8e851738a449ecdf406090c0aa62098766cefccc4275379bbc98decba800e5f43e528dfd790f180ca63b96f3a400d2bcb9749f0e73e9de11f60e516a33bb55ef1e7d17eddb2b6994ec25dade58ec62b53b51ee0c930feead2e90fb947b145bc51dd8b899c9b6ba0ecbce63faa695851b452f}
\pessHexLine{e3cbeec4f1e1d4c542eee4ded7d65b3f3987feedd3453dfcf6fd3f493373aafc41d5bd7dffaf3b0aa20bbd536edae91edeeda97e3235c4a23867524997012fd23d255bba82f832e82a802e34fe966093aafd0d26f8f071492b3aa30feebd874176a8f648792ed8dab7440dbf671111cfd9fd617e6fd0f72d39cc55aa5922515592aa1c20abbd430a0c033f97cb383087b6fc81717980461fcfdbbd4bcebbae3d}
\pessHexLine{ef0f0cfb55fdd081723861ec8d959196774e06293cc6469e80127b75b1627289c3cb6db82a25f3693a9779458d90cce2bde133b109a1ec375e12b91d498d12e7662f776bebc6486deffab81cd449b8cbab8d4c46c1c1907d77d67b62ffdf21f627efa951f8eb5e89482aa6ab8ae495fd27c27f504b030414000000080000002100f68b210563030000ed0800002b000000757073747265616d2f5175616e7475}
\pessHexLine{6d416c672f436f72652f426173652f4d617267696e616c2e6c65616ead55c16e234510bdf75714e2e2017b92f581435040d928889542b4bb59c1012dde9e99b2dda8a77bdcdd13ef80905688c372e4c28d0be27ff8077f096fdae378b2768859614b764f5575f5abf7aa7a8e46e2dc568d53b379a0419ed0f878fc093dab0bbe6459a574a63545a727c79edd0d17a978ce9aa5e7826a53b0a3b34ae673a6717a}
\pessHexLine{4c5ae56c3c93f454b0cf9dca10a50c05f8a74a335d3e39bfb8babe48c5591de6d6f993dbb3e805cb528c8e84286d516b16429595750101d284ba3cd3b3f4895161639640d6739d5bc7e963a04a5f008175a2aa33a0a1dd24dbc8eb2003a757d69552ab1fb87830f5ce86bb877c25c35cabac8d5579fa9ca55e2f85381a7d203e24945928331b2dea4c052aa59b2923352d794db0340555ce6632535a05c55e88}
\pessHexLine{73e5f25a8551f49520bd765cb209239b7dcf7918290850317e4c2fdf9c75c5ced3d43a900eca58dc20186c434f727249eb479a43266b7443921e5b673a209f46b5b6401a32b26452db0e106de63668e96485a36839b7105d99aa0e944be7801dbd811a4d47950cca1a0404a70c0801c14d1ab5f640029710ed191e8dc43de67bc62f95ced885af2370445b93db12c7c90c4d759be46834ea5742761a61ea3bbc}
\pessHexLine{db3a602fd3abec55a4481a920e0e275dd3632725e02b78bad9fdacddfccd3aef8f864ee84a869f68f0f75b2cefa0a3410cf53478441f93499244103e830c815f60160663fa8e1e25091e57bffc4127a770afdefe464ddf6f9221addefc8eec0328515c2c6a758314436a920476448c85d05c96720fbe09e8313cfbbf6046fb31ad7efd6b1f17c89cad8bc02ecf21f575b90130ad0d4df03dfd8cfc62639cac75}
\pessHexLine{ba461720157aafd7911e46f44e0beb9df1a0ac895afa452d1d5ab08d942e365854ea5e2e7c59eb3e1379e4fde7aeda4378b997933d6c20fdeacd9f2025012ba7ad847927177df42feca13a64744bfa76376648fb6c1dd9286e02c25fb6bb19c3ce7d15726b668edc5447219ab5109f4fba939eaacb2a6dd99960887533a4b8e6c5047fc348ec7ad55a2bbb7c29042e9af8b3338db763babd1a0f98d4a7bd2be6}
\pessHexLine{b049bdbd4ff056e94d69770bb7c3da5e5b91a7e39dee7f17dbfbcce99dc2d37dfa1fd450d96676b770ef9bd9f747dd1bdb1e2bdb718d2d4794cfa5997117f8507d71071d5c651bcbaf651e1e4cdc95ff1ff36f3b72a7f15a63ef4d1223ff01504b0304140000000800000021006e6f143d10060000a917000028000000757073747265616d2f5175616e74756d416c672f436f72652f426173652f4d6f64656c}
\pessHexLine{2e6c65616ebd58cb6edc3614ddeb2b587433466325c8a20b072eea4e26add13cebec8ac0a025ce0c51499449caf6005d16fd8002fdc17c490f5f22a5797826766ac3f08c48de7bcfbde73ea8a7c7d954b42bc9174b4d26c51179feecf9f7e44357b2d78cb63939ab2a621715914c3179c3ca3cfb8d558c2a5692ae299924672d2d968c3ccf9f918a17ac518c50454aa60ac9afb08b3744637dce2b465e9f4f67}
\pessHexLine{6f2f667976d6e9a590eaa4d7453e325a67c74fb3ac166557b12c6bbb2bc823bc6e85d4d8471bddd567d5229f0ac9f29f60417e5614a26b346f16f9afbc29f73932ada852bca055fe4694ac3aecc83b490b98b6c7999fa966fb6b7072fdfeece9f137d9b7c47e5144cc09bb6345a7e915fc5788bac547cd459365b31b26577e150f88425c0a448ae3af08369306bb6f18112d93f69c22b429111eec90884ebf31}
\pessHexLine{13d608428b822995074313f9b42cb9f940ab6ad52bf3e217c0eb245fbb736371ef3bc9c21a29b82c3aaecda28f1fa9e98a74a00eab5bbd4acc5f481c512fb279072ad26a2124d7cb1a009742603b98c565b2bda2cda2a30bc8b96be175ae612a083885df44c32029cfde501caa61b6d91f2c52ba07d02e5741d64a7480a83487ee92b50caba2814438e30ff02db77c6d68cd14728025b135413c261f9789dfa3}
\pessHexLine{696a693d7fb5823a438b8ad5b0cc6d320698f8a996157c0e33ccd39c404fa05153768575f92c04c63285dc2e9964192146f1f49ee8477f0da2446097516091c2241f6473cc9a40c89fc9d14922f424aa7cd75a7b8eb06e650f17ed23b7c1db6a4acc5c74d2471a75a6a6885862c68b2da420aa9bc345282d4292d6f0ab6bb8a6c8895b21cb687288f1c491f48498e45c3772649bf9d90d919c9cae3dcbada9fd}
\pessHexLine{f962087c9b2f8692e2f3202de1d830ea8e67af845c309d50ad8f9b614583aad1282d0d6d6ca225f4b7b4b794501a9e0039f5aa65ce753ffe8e1c428e3db11c35b97409da76054721fa14e858b2b94d05001bf1f1f3dfff90f75260736d6bb389441e437889dfd31f92276e4388d5a5ff355b4245e9730ab9af0cac31cbfb0ce38ab4a65f81c2a092a586c1b85c5d495ec68a7618cc18cb94141b508f3931869e}
\pessHexLine{90ca028cdfd77db0636f74c7389b4da33679e18abca3045c9266b6692bb67d08b041f69efb528ff4ecdee98e48ec7536843c3418ddc74d84d8b0cbba2134abebce60522b94d33b03995e5912cca5a813377d2101bc293bc1eec4e8e86c737a0c2e00f39b06e05ef13b567a68bcd14c82dbda9342752d6cc6b21676caead7997c421a13629bd96e0c6ba540e5acbd7fd2aee2ca83c9935973c3a5684c472293da}
\pessHexLine{15a711d0a341af391f58648865ecb0159af5d3406afd1c65ccd7e6b07a42aca67ce8e17c28daebbb60ade1342a155428ee5bebad0a9afbc90699a2b8d206480c824f8dd01ce2423061cce9b1113622d60dc7e2b6811a5f7b0a819ec31bdb614c3fa27027c446053cd4e0d04df7e65d9f40d35ec7f6d09c908fa8e06828403746d4d78e3c4a7280ce636930e38d05762f225f6d4c6839fb524ccecd0f45e66335}
\pessHexLine{86f53e5220d444d7f1501ae636ab308419d2b886c9364c46490d3d0ce12fbc843b2ff47e98b6214aa4c41b1198449b2229fc11f74b8c8da5b92accae7768b5e349bad569df44b40da6451a159bf4eeb0731cecc7b1768d42dbddb9a7c1cbe8f557a85926443b4218b6389d69dc77715525d21d5be3d4be652c23a5208dd0f12ab269e4f32c55a0e727e2816106ab690cc3a59dd8ee99df333700ef9ee1f17cb2}
\pessHexLine{71b0f1e78e72abea34ed83888e9c57c3befd7500fb76e2e11e38fddf7bbdd973b60f049e8466e7ec089a132d6381d1797d9f4c5cf7365ebc07a5dadce11e75ec31fe4a936bd3d863aad8967967b63eee380ff403befdba56bb3fd889e14064eefe3c9c73d3371487215f2f2c0fc7be6dd45bc3efa63e0c1e6d18e10db69a518531cd8e6725c73f65a9c3eed0e6dcbb09cc79d7e3573787c1be58a165d62f83f4}
\pessHexLine{c741dd47fbf35fff7eb75e711703923da82f8cf97a8a266f463daae07427ec96ebe5e86d86b78edd61cc81597326cfbd6d678a4c522db370c38f6f16468476421ce1f6ec38e2313be3a686f8d57db0466c27461cd679d5907b0f72c31a8fff172f5c1e20c0e4c2519699de367eaf639e25ef13ff03504b0304140000000800000021009133406ee80500007f1100002f000000757073747265616d2f5175616e}
\pessHexLine{74756d416c672f436f72652f426173652f4f7261636c652f4d6f64656c2e6c65616ebd574d6fdc3610bdeb574cd1436d20568a1c7a70e0a0aee30206d2a669dc5310185c2d774d542265925a7bfb71ed0fe84fec2fe91b7e48d4eeba495aa0975d882239336fdebc193d3da92e4cbfb56a7debe9a839a6675f3efb8ade0c4bf94a8abea6f3b6a5f0d291954eda8d5cd6d58fb295c2c9250d7a292d9df7a2b995}
\pessHexLine{f4acfe925ad548ed2409474be91aab16d8a53479bc5fa956d2abab8bcbefdf5ed6d5f9e06f8d75a7a32dba96a2ab4e9e56556796432babaa1f16b88f54d71bebb14f683f74e7edbabe3056d6dfc083fa95d89ac1d76fd55a0b3f5859a5cd026e7fdc818f307261b4b7a6ad5ff7d20a6fec078dec1da89e9e7c567d4e5780ab97f8d1bedd02a0a61536a0a8bcb05b3256348048348d74aeaaae81d9dd20f1c26f}
\pessHexLine{7b490d2e154a3b920fa2e1f38ce9dac2bc5c3ea15e58d1492fadfa0537c62b68656ce76ac245ca56fdedd6a946b4e472ec8e601e6979c08945bc2ffa24bc321ab9d7b0259b819f48ea8db24677f0bd7243dfb70ae73ddf3cfaafe08aedadf4e13cdd2b6478f0d4dc0abd567a1d0cf4d6c0e7ae06161b6999297a593511af167e70c07cb395778382771bd10e78342b9c169e1c829c809bd0794e8c3e2d8d7495}
\pessHexLine{363ee2c206bb10199e1c83c15e086ac542b6401bb6c9a414518a09d821b1d4706e9df2b2aeaad7312d8d3176a9805cc24d4dc98cee4972a88b06e920fc335000e5648d030446cbb60ee4d688c0a16064411de6c7099d97e8f3956223147c85ed8c704687a14de09b7bcde93683f61c5de1654db097e8edbc1d1ace39c568be6387e8fe56a20288d8fa65c1aa882bb8e6856e38dcd1116f181ce09483566ece19}
\pessHexLine{982444c6e74fe91a9949d7c7a5e0a6a3c1cd98768218001a56d43258d90d8290ddbc32bff622c7cd9927ce7c260efe44abfc360069170a1c80034e76001d808cf5922d4c365f663f2eef60ac7c9abc48e65f5be81f5cef0db8a236884a21ef0e31b991135be765e780e6c6b49b490d03c6c9f65891749a80faeb8f3f333f26a94a36754e90ec949fcbc114c4c445f09fb7ed67a929319dcc164156c27b48f880}
\pessHexLine{1def321bde970caa0fa25692bcd89c59de09ae4b78c262b4a31909b4246b99ef4fa6ea341aa1a24447613accf2abf9b547a1001166e1cef19cfe686105cf23c000d6a5da5330cb2a98c09e10854f29c509d651514ee9e82e1542acff80f17100f9a758d0b9412407eb8908e1e4716de55ae1721bb1e38e20164e220d8cd4ac5fd0ade002d8af5dbd9c96770bebeb77f201dc954fb8ff0141e56f10d0d02860f0}
\pessHexLine{3ea3ba942b50adf7db397e237ca9dacfe89237ed14ebb4fa48819dc1d795b457c9e15935dce59bb5015f90a0b030a7ee237b025ec174898fd17297718c4f2374948e8d0425851e5b315c43d7988ae6d3f0da21e1e92e2b23a819c691378f459427958414ee7b3b2c1cc4af959e397ee8f689e4686880bb952b1fe73936b0602c81266616175f7163096bbf51f7735c3a7b1116f2b67878dc9776c6d5712b016d}
\pessHexLine{a861e8d6a7e99ac9ec6ad0f2c1f35f8af5ecc55e864b937ccdb86457494858074b9dd862086a2139ac11a3eaa24a0e96eca4d38f74c9a619ac0d85f661ed388f534a16af4269bf287ae7c934ad24a538a00ef9467801264e235b0a6770795443df2d3b48889c470e569d47b4e487bc67a6cf63a011d53749f8c6816285b9ccdcbb3d599e34665619b32a28caf4d70328fe3e096481771701ceb0ccc40491763b}
\pessHexLine{7d27c150543dab6431ad4e05efa6c6fbbc402cb4943022f254efe644794c31c738b5d18de9fac187bec1518f85fca931078e1f95aeef494606276cdd6d22118931b0ba8ddf3ab98744fc760ee12d0fb20f7b87c3ea2566a94dedb65d37f3ab9e6b5504ff38f7f7303b27490d7d7b3b1bb4d5ec230835c378cf9855962406e94e2439be31236237ff1bc8d1a3d15c79f02c89d2bf847494b40f43cbaa390adff5}
\pessHexLine{7cd08312cc3ee182e8ce2b347e3b2d79dcc52750fc6e1b13f23168ffa7422e602cee39fbc74a9e05fc3214238b110699d4cd13bff03989f6cb5f9169222ca6b7c9fffd10b5b909fdf1662fd683a1a45e7a4adf8ad625219a75acac3fe0f54c52c3733902f342f1e1f737504b030414000000080000002100e5b495a7bf040000e20e000033000000757073747265616d2f5175616e74756d416c672f436f7265}
\pessHexLine{2f426173652f4f7261636c652f506c6163656d656e742e6c65616ead564b6fe33610beeb574cd143a30261121f7a3010a05e230502a4bbd8dd143d2c16062d8d65a212a925a9384290ffbe43520fca79d829924b60715edf37df0c79769a2c55dd6a516c2d9c6429ccce677fc0e726c71be435834559823f34a0d1a0bec39c255fb0446e308746e6a86151f36c8b3063e7508a0ca541e006723499166bb21212}
\pessHexLine{2c9d6f44897073bdbcfaf8f58a258bc66e9536f32117dc22af92d3b324a954de94982475b3a67820aa5a694b765cdaa65a94055b2a8dec0355c03e699e95c8fe5639964967c8a9e4c3c64704bfe1ad6a2cebced855456072218b8389decbf12bf19c59a1e441c7a59256ab927daa5173abf431f06ea9534ab3256a2b3602f383499e382467a7bf24bf52ffebb22578d4f2ace49a3afea3412dd08055c033dbf0}
\pessHexLine{1278b516282dec04c9284916123879898c3b78808e21e355a2b2acd11a6586bf19503b09f5b635645706d75e4c5dbca40c8cc135095475e05d4efae50c1569516912291515fcb9ccc17a2086bed82d889ce208db9243429185864d430c64aaaa4bace88cc12d25c4be89902b0a239505d338e01411b85e0babb96e61cd8d30906db92c9079354b5ea1a109c198d420c5a04462f1141650683aedb86b231a1c10}
\pessHexLine{bc274894ca21375e1464b8478cdaf84a3a9e7b5ea8824e0ac6ea867aa1d1f7ab67fea47235c01ca28a5278c8544341e6f091dbc704e8ef240484798f224815bc610abb2d514c860e8a63abebba55ffa1f4940bea482e884e43594f3345d8323b42a84b2228904d15430c9f4a1b7ff86ac73cd45d43f43ea1c23900b753be7a6a6a6584c36eba5c6367f7c08d831bd5c3c6523b4ac2bfb8d111c14972c7b5e06b}
\pessHexLine{5a7d0fcf50fd38a51a1e5ea3f93148c5f11b4482770e4fa648e142728bb4a22b2ea4a1557b4f80d741308af6371d979d139d5bee8038f47f7ec37be203bff72ac97113073c89a7743e514e4013ea4de9ccffa66d31f8ce2f89dcc89f45248e293af99318949cf6cbb4c6621526b6ee2e1f6f1146d36234a36ef44cb30e2ecf23934a3afbc6fa66389cc3be38166598049477422be9d292f1350dada6f26c644f}
\pessHexLine{7478d37fa47095f54bb91f4a8d85a03a756068cf884e05ddaaf713e6068932431fed07b7649869ab2a54b41fa2d62a0fcb7a022d6ec0803d4213f051bc0bc2b55f7bb700d8c8f9971ec60b95f697579aa6a1c99fbdfe78e6c5eca62ae3d2edd1b56b87756f881c365a5561c1bba0c33a9c88b66b2855517152b71ba65554c3ea7fe9d7638f9144512e3b71479f5ea035543bbf04bde9177b94d2a9c48de7642a}
\pessHexLine{87dd355c44b4b868b2294ee133e9a21936e321e86effad86406fd37590dd1cfe12fdb5c08c2808adbb335ec39bb23077cb7017cce30b83b98aa62a1c25d26f62f0a9d3940d955ff6527c21effe120e694298318a9faf4cc9422f74d16fd47fc9923d4b515499e7117f74114327af48a15071abc53d4d8da5fe6ce89a73ef08bbd5aa29b641b7e1e60b42f037dff8bef0b7e093d7c5116deda77515f2befbbe0a}
\pessHexLine{865aeda8b0b2a95cd08e57bf6a9e1b8fe7160844110e75f0b505042fb565dc7e2e55ca2edee010ea221ff8bd2f4d6c8e4d341bf0bc2dd9cc6942c20560496f95f3d4ad8675eb54e95f88f0ae9bfbddf776727c2b8ee784b6e98a02eb1d7cdb47df4c7faf4636fc34b4df9d9f5bac4873357964b90f2f3caf7f02504b0304140000000800000021000ca9d2115e030000270800002b000000757073747265616d}
\pessHexLine{2f5175616e74756d416c672f436f72652f426173652f52656769737465722e6c65616e9d55cd6ed43010befb290671d915dd14ed81435125165aa495f82dbda196759cc9c6926307db59ba204e70e101100fc49bf0248c1d67372da1489c12c7e36fe6fbe6f3e470c69e98666be5baf230115398df9f3f80d76d81cf9037192c9482b8e9c0a243bbc1226367a8903b2ca0d5055a58345c5408f3ec3e2829503b}
\pessHexLine{04eea04027accc294a6af0b45f4a85f06cf9e4f4c59bd38c2d5a5f19eb8e76b9e01c79cd66878cd5a668153226ebc6584f015cfbb65ea875b6d4d2b3a6cd290da4dde7dc574ae6d909f73c7b2ab5df3698bdb2a6b82deed50beeb3132c1d6387b33bec2ed041e911de77a988ea5a3a8f96f65767e97d05d2251e217656c89aa84aa3b9829c3bdaa4e4684b2e105cc52d11cfb7e03cf7e80e601d1fcc3468b927}
\pessHexLine{de07509384ad4502f1b4e2ba0021ad68a57719c0ea759bd31be85d56d7a0905cc98fdc534ef8501987accbab788eca01a58c91a2b596402197eb19ea42720d2be20793f9a59eae4098ba697d44e92bcfa2ec0e45f8c898e635ba26f0d84b1f849ac1628cfc4dd13220b424bef3b6159e68422f23558e161940c07b3cacbf3436d67f0d0760491ebb822338a7c6a663e714952477a9a2145c7606a0f06485eef8}
\pessHexLine{58ba8a6f904c2a64c1733226120d25fd3601d1c6e97b8239e90368d54131ee3df9ba25bbbc959afaab055eece8657d05bb0f1169286abfd3491aac4a121d7ad29304b846fed15bbc6aa8cf07c1c424a7f4efc856ad9054cf452f7181253404021385a5ef2e2b15de67990edee1e8983c49ec14fae540a370304b3a1f77ab44631f3b146224be63f90772ac661fda2d6fc51e3dd1a3e315179e9e009fe07afe6e}
\pessHexLine{f5f3c7f07c0c1c78e2986e688976999a96b653a76f6cc2e7ae3dc16ad484287e94997a05118e9c24b8365a0aaed436f8476eb80a17cf9be863194b8ab1a664e14b7f7eb4c97f343472380db07f6f6de4f05701e0d7b72f3089e6d8034cf7e2462fb4ba34aa88197b852166cd2c960ade314643e486695f6a22639cf472333e0bdc96826bf8207d05618e8d0e9da0edee707f2d4d80aeb62ec89a601e1244905b}
\pessHexLine{1b0f1c745be764655352b23c4ecbfdb8e1796e71137e297462b2c73e825f5fbfdfbb7615fa31b413238cc8dd0976ab6dc62db337cc4aaf66b1b85da73b250613794490a4c0289ff833980422f4e7fa378fc91c2e414fff8f4568f770f0d39afd06504b0304140000000800000021001167c65b9e010000e10200002e000000757073747265616d2f5175616e74756d416c672f436f72652f426173652f537461}
\pessHexLine{74652f42617369632e6c65616e7d51cb6edb3010bcf32bb6e82539880e7ce8c1400faa612001dc2255829eb392c6d60214a5929412f758f44bfb255dc9711e689b0301893b9cd999596466ddf58720fb26d159754ecb8be507fa3ad4d8827b4bb973340f2305448411b535051c38a2a6c1d70894f75c35a0a5bd2027157c0471a41ab10a522a4a3c259defc481b657ebcd979b8d35f9909a2ec4d59316dd825b}
\pessHexLine{932d8c69bb7a703046dabe0b4901ecd3d0e66e6fafbc24d30fa5cad0dfd37517603fe962b6c05e62423851b0ba781bf89af433a7c6496973cfee1025aab047b80eba58956ed42eecb56c97c62cb277e63d157c4f97e24a8494c5694a23aaa4eea81b359f9de8dad0fc8e5ad198bb47f4b71946c51d499c331abca69c82544973abbab67778f82735a5430f4bb4150f0e46a1a5784ed2f948eca7cc55a9452d9c}
\pessHexLine{9eb77132821a04104678ba6f30377320d62bdf253da165273fa692a726a23e544a633cb738ca3fc738b9cffeeb9d767af8e4fdfbf1d553069694fe31732ecb80915e477256d08a4eed9cebf7adfaa5d547da0c95931aece71ae8f7af9f54683d351e8c811a7fb99ffe9b3f504b030414000000080000002100a2d47fc2f50500000f10000033000000757073747265616d2f5175616e74756d416c672f436f72}
\pessHexLine{652f426173652f53746174652f4e6f726d616c697a65642e6c65616ebd57cb8e1b5510ddf7571462630bbbf358b0b034886114949126214c02484423cf7577b57d49bf72fbb6c74e14294468346c59b00d62059f80d8f103f30ffe124edd7ed8e3692723046ceceefb3855754eddbad5b786de41962f8d9ece2cf5823eddbd7df763fab20cf98855eed37e1c939b2cc870c166cea1ef1d73ccaae090ca346443}
\pessHexLine{fbb90a664c77fddb14eb80d3824915147211183dc12a9d92c57ca463a6a3c3837b0f1fdff3bdfdd2ce32538c5a5bf48455e20d6f795e928565cc9ea7933c33160b546acb643f9efa87a9b65e5e4e6086aecf1e6486fdcfe098ffd82aeb1e75d0a02804f2deb5deade107de87f480ad0a9555c3c830539a9944c5fa0522997360e1b4e79d3e6c07bf7663747c4a8132467341591a2f5dc489c22f7e74a062b030}
\pessHexLine{5746c3013a5dbdfef9f2023fb447774e7da2434b3355786946f96c59b8d579ac024e18ab819d1bce95014e9652901508260dc16f0c7631cab086edf09354186aabe78c4d9e32136d8d324b2a00a8cc50050ea0b0a60c6c697840854e0386a71914cb72ae2c40b90c5856ac3ac11d01088a7da74ec10ec7f352957001e979835799b6e32c7796262a7876a64ce8e746cfe1e761faa8920e1ef04d16fa184c2952}
\pessHexLine{71c122cd90f69171dad632503647f229e415c618e939d5856533a0336d67c2c6266d492da94f88a1cea09609baa666ef9846745c23f6e96cc6863da2da3f4a9ed1688477f1e92b3903f152a75332ea8ceeeb18aad861c54ce5a9334af202d47a41933635ca9359b3b8d6b2a6bcda29af637e3ec608109039585ae7cfa60edb61602e4b832cc94bab26387cad742e1365e4e5669caf70e4d2c22a498a111d644c}
\pessHexLine{bdeb69dea7de56047d1aedd1eaed6fdb6b7d71f2edef5b984f948eff0bdc2f4afbefc06ee17e5ea63b7023cc8c69ef133a465d0a7941abf39f68f5c31b3100cd6042565c5ec892cb8b2e7881ed06bf8e00b97b78ba963f7d4c6ce31ea6294e065cb911f8e5b9e0ebf59e4e33183eefb2be65fafe7e18eee0eba6e27438b7c3a58f6eead4e372f2bf3935bcb1530fca78b748ef7622a8b322405efcbac3136750}
\pessHexLine{6acb014675b444a99402d5144ff142dbaad40ca5b0e426cb22d205a939cea89407577d3e7dca8b1c37c409d56533e488b2a829949d45ad0f4f897aef285bfd3afdaf86dd165a87ba277fdbd56f6ff3d58377052ef893a6a4c79c240a77248fdfe721f5661d3e557ef7dacdb277d6e96abf0b73af71dc4471c57dbb11eca318bf60936da880bb5f0a7f33315be6193a86021a68e9b79e97daa0eb9870a04a5c81}
\pessHexLine{d252b875572e8ab580b8eee4ca4ed1d0b81e6062954e657fd302480b87075c554ed94ac887fcad60eea6a99a90dfd58fbfd0ed1dcab9ec5c93de5b333b724571f5fd9f7ffde1b215c3809d2c1dd7e68c9e3a418ba48c0795b6e8940628bd491ef3c2772359340647294feb9caa5f0469e06048daab3120c6811caf78f5e675b394c7c2d95847919fe4204d369df42b758e1b3ee8b421e254e812a633b4bd3a45}
\pessHexLine{2be6ee62c3015a23d730146e7a53447059255e1bc9b84ac17fc06d9581dbec55c7bc057469b903b4cd41c7709946591cb6327b15e39b07046da0382c3f27989e29a4ceccc53ceaf243dc6cd1897881b6728c8e1dc4a331dd49796d582c89526b959ca981f43ab50baee0d8939a513cd2cbaae476a5ddab96c3d5c56bd203298b1a1460b99644952ae9f6d60e57d1cddd8cdcc86ed6df248c48e5393aea6fd044}
\pessHexLine{1ee57e161de5f0f83be99ce6ece6517fc52bbd8ebfd2420640023e002e2fd68fe7ede36c2e243485e1a06acba41f53f170a2e4d03f632b5f4eaaed56777c806c36b17288655f6f219d5cd589dcec883ed2880f9f0053f481776921f5af27a502f5b4bfa3b0c2d0b8a207e6f415838e0d7164e104d091fb5bc85949e90e317af88dc4116c7a8ae5d07b0dddf20c64f45dae59858166b0e7e2943890e7fd164ba7}
\pessHexLine{16476241f80a5ac8fb6489d3873185dce25673598ee1a9d937d3aa77739766074dae5d23c454c149dab6710f68e3115f1d720fc51c59d1b51da83ea661fc8414febd264b24c7ebb381d196e18dd2d125a4347e15af9dbd9f5c5c95b2d5aabe7fe57ee434743f1ddf0632baf9e5264bff06504b030414000000080000002100f74623b7d1040000950e00002d000000757073747265616d2f5175616e74756d41}
\pessHexLine{6c672f436f72652f426173652f53746174652f507572652e6c65616eb557c16edb4610bdf32ba6e845422bdaf5a107152aaa1a2962d4765c39690f4120af9623716b7297dd5dca52830041511839e7d06b809edaaff13ff84b3abba4488aa61d05492f3297dc79f366deccec7a6f101caa6cadc522b6d0e37d38d83ff81a7eca233c469685304e12f01f0d6834a8971885c10413640623c865841ac619e331c2}
\pessHexLine{41b80f89e0280d023310a1e15acc68979060e9fb5c2408c747878f4ecf1f85c138b7b1d26658f982a7c8d260b01704a98af2048340a499d296363069f3749c2cc223296c90e533720377bf1e2a8de1f7442c3cb7cc6278aa74ca12f13b461b2846d1ec6610ec0d3e0b3e87338d19d31443966b04e3769920b838a3953781c905b0283290c56b23384b204b18c714a505ab804972a991456b901536a48cd2413f}
\pessHexLine{6e7fb0446e950ee1a4f1b2da4c4b2541185057920c676bb8a839feec2d2fbe81cc93f47b031249e59aa38119264a2e1c8b8b1f25d99fd5bb88b38c0057c873cb66a48ace25e9eb1868928a5893958d85097cc4b064498ea1d7c69053e727902c4543c26323a1eeb39daaccb39e317e79c57414665a2c09e5489e15c2599de32e1b437a2961ce12834e8e018c9b492c985d091b77e5dec52729ff9cab5c5a4179}
\pessHexLine{48d1b28859160285519690212adc3a656b417b1318c20417c258d47db8a2946000507283f41286435a3b3e2725e460ae11ef13b820eabd42497a086d116152429e6d42316bf29f52eb44c289a938cf33519480eba52d50bf752aa215211f136f3865360898b5d47e39f97b2e5522282911cecd2f94b067ae6b0da7e27f51071ed6304d71abeff45249aed2ac2c99aa10964c0bffe6653373afa87d25b194dcc5}
\pessHexLine{7ba828b18da6e943efb14866a8ed26fe3e0c4770fbee9f792ee1e60d8cbea5dfb088923ae4f6ddbf2db8a74c249f18f2496e3f1ab105f9036d6c413adba9339dd0348b7005b7d76fe1f6cf3f1c3689b933ba2ba116769bdcedebbf7af434847618f4a10d772425f53ef1b883b945eae6da018b7a73273ebdbeee72dbf2f9781c45edf4bc37ff1d74ee21f1c5ae34cef3d9ff4863b0338d933ce950e061efbcd4}
\pessHexLine{9a93da7fdf43c17bf203d45a3aa93fe8acda1c4f3469687c809ad7a30b7af78f33a2dd3996887c63d64eaaf15a228d8a87d6501b4173367df7dcd069fe2248304d197085d34f408a3c02f47a5b4805d096c5766bdcd57a5407a2e7499b6b137ddac0fd18ca0f32ee37863a8c5a39f504fd99d371c7017ad12c83197296d3bd8ece1ea13bce37baa3f81a2902758653fc6daa249625d94adc439389887e559478}
\pessHexLine{35fe1a782ea7b8b29b94d223bc2c3a70cbc92be8c554baced59bd720be745d220899f6897e91b9b83c6287de4f334f37d78d75df6f284c296bb33559c76c89106f54dbd02c2d3705d01633745c1d2902e074e73464583f5e578ff1a605364b4f85d6b560ae6dc1d5be3f8ddd31cc92c18c19ba2816eee95685ab8cae38c2d6dd5e0099aa970b839e2babf22cdab56bbd3adb5d7727da4bb44080f777ae773f65}
\pessHexLine{5996ac1d09b1130d2f5d417cd5ac67a7ad98fb3f2b57a4926a08e9e208fb05d92e7aa56f320eb62809f9abbbdb90c40fd3a0c3dd5f81887465e046f2cacde332b92e57aee49b64fb551dd1a54c2bfab68678e5d605a14eae1529da862bc62da92f177aac17cd2b9cd7c761351bf18374f691b9f6ec48f27bdab5c3a4bfddba2823ffd3bc55ba65f33f08b7e73f504b030414000000080000002100ba7c71cc07}
\pessHexLine{010000cc01000029000000757073747265616d2f5175616e74756d416c672f436f72652f426173652f54656e736f722e6c65616e8d90414fc3300c85effe15465c405ab3a9070edcba6a87490309d81f3089d75a4a93ca4937f8f7a41b20b8ed16f93de73d7fcb0ada387eaa747dc63b7b8ff5aa7ec097c9f18e6934d8788f6731a172623db233f0ca9e29b1c32938566c46b23d636d56e8c572488c94d071b2}
\pessHexLine{2aefc5250173d10fe21977db76f3fcb631d04cb98f9a1e7fb370cf3440b50418a29b3c03c83046cdc540214f43e33bb30d927fc6549afd91daa86cd6a595d9970651e7b7d86bcd2d6b9683b0bb76e1893339ca04b0ac6ee0162f631cb574b73901ec7b49485da7dc519618f07255a158f1c71c5180d26951e01c49a50455e305b0846e81141c0cdf11159d4819f3ff04734695d8ce9f037059f802504b030414}
\pessHexLine{0000000800000021006a82ac25e7060000c02000002f000000757073747265616d2f5175616e74756d416c672f436f72652f426173652f54656e736f722f42617369632e6c65616ecd59cd6edb4610bef329a6e841a22dd23f871e02b8ad6bb86a20b54d9cb43d188eb02257d6dae4925e92b695a240100486db537b687aeaa5e8fbf81df4249d5dfe4b14455932d02071c8fd99fdbe6f679733e31d433bf2fc}
\pessHexLine{8960e7e310da960efbbbfb9fc1cbc8a67d4a7c130e1d075467008206545c53dbd44ea84349406d88b84d051cfac41a53d83777c16116e5010512804d034bb0218e621c42ec1f318742fff9d1f177af8e4ded300ac79e089e656bc16b4a5ccdd8d134d7b323876a1a737d4f843880f030720f9d73f33967a1e647435c06e67b8f3c41cdaf1098d925a17a62566a84208fc70dfd21648ef935e32fbc9b74c4b724}
\pessHexLine{1c3b6c68f619a744e0203a14c4c456c16ecd9ef038b52ea9d0b41de313ed5338213710a22a9e005f20352b0c34edf59805101345a5466828981d04237c8938ca8e76ad10850c42040bd7d40a513920dc866f9833a422d43c9f0a225b4d80e721b8e412ed710fff0a9738ec2d0999c741d96321112c9c80e510e69a4af0002d62bfa671e2d20077931604d0a4710e055ad768800c11f8cf2e707806d30f7ffe52}
\pessHexLine{9c9b80fa51e1c40e8f5b9eeb47a19a93adb56318b8e545c6e08d40a058c97c23b696d0350191265b8f82a562b51fee1141694568bf8c860cf573751dfbef16f673ec7fa601fea9ee6fbbb01d0f3ac0513fb170dcf7cdd0ebfbb00fa388038383cf01d76f4bfcc75711bb368389eb02d3cd3dd8025cb9a2675fd3be3c0dd091ce3487ba2e49880c88ef3b9375e928326d8643d061a1bd0f6f321229d544375c07}
\pessHexLine{4d2183d509c4728891a3553018c8099ba1715ba4a1664d8a2dbc9a528e182d746082a314c7db98109a3880e14412b881d322f20ee43c132eeae7d9ec8611db1e14bcefe1beb5010f2c18dc96267509f6a04c6d3b7f6dc9f79449ec3a897f7aa3be3f60fc421eb36b8abde8a9f43604868fd698f0735abd96748576dd72ba322185805329811b3973d204d1f049a5311649636c5e1aa3461a63b13452824a69b0}
\pessHexLine{31d3c652b7e67b7d43d7576e76faee1fc4942814bf9680afab4b6905a5cbfc224535246912049e75b6e8dab39bdd160f77ade642c82b4d3930ced26b4e516c753d49ca6bd59ea26448591cdb5e240d7ad2934963544a633c8934c622698c7a6990ff4269b0ffa94e91449db8f99dfe24a7a8bc42c353e4d05138c038ca9dd384d3f3c146a3a1d49891dd24c6462f11a3787f188b4817bfcd8bfc00a96f7ef38d}
\pessHexLine{78df8d4d6fb991edf6e338bfa5c2cb377a958ddcad1548edf0eedabbba7411457df1a83c505dcd07a42c4b9d606e93776be5db801ecb17595f0f954261662db33c90f964e484ccc70c89487449763e9355aa3c2ab93870da666f8ee9bb8f45d7c657e4883f1feee5e3967a54adc520fc38b21c6653c25fc97ccf54a8e81586e3abb5c700ee7e87134a1c33b812e1407d2582b17713eb3cfdf0b70ed35fff85e9}
\pessHexLine{fd1fc03a31306012cf1b99d209cf5546402619010dcd20720798bdca5b26cef70632e30baed2c6dc807e261dc0e3e702f6125a124a9251a0199901977213576ae0a2b05c3ea4490fa63d596639236606548fa922c670e253655dda1dc8b74e117afc11752534a14a0cc5ce182c66718ada6d4c6d61ff24eeff62b042e2d4891d0c5174a4670e7cefa6e0b30c15cc33ff11896b1ade75adc7aa4989cbae9068c4}
\pessHexLine{f964e3502986869145395ed10baf2d15b0245b7650989180d92a36dd95822975923d8e77cae90b86574acc2951ece4a8cf2e69b1ed6c53ee54c68e6d5bb29e244e183f3fe6f63c5dccf5ff7f9ed6ccef5ce22bb753e825b6f45f123f516eab1f7395aad912d6f749596dc52256a96857ae66150a75d5f5ac6eeea0e9eae58bb8573360aea23537a25cd34a4a968232fc54dc42ee4f05cfeac2f4b7bfa6ef3f42}
\pessHexLine{4faf2f5dad8b3c2d5e5d34285f75a1871e7c911dc06e750d6bb6f1021b933980fedfabae6f55cc9245afb8e455139335db998a78a952ae5e290a51418622bc6a64b46c5b6674adc5351b1b2d41355f2feb42b7b51907cf2d6ea3cd58ae8273646937aed76b84b70379556bbe44d1c0b97bad558077e5946d9ca42f02ae0c36029e17124ac08b15a7e5c2c7c76f751a3d3c4805ad5b391d5c744bed4d5b8e914c}
\pessHexLine{e76bafe9959eff5fbe93528a95ad0a48edf8201abaea498941e599ce03c5648cecb94c7fbb517200fc325dbc168407be17d041c31b3ad5b18988ed5c45dd2cad56708a998edecc7b9da68fd4b2cc3bd3b053dd9f6937770f617b1aace1e3ccc1dd5b76a2f6965e447b95e4139072f17c5bf1ff06c4737791b395bb9c55fd96030386cdbac392f42b0b609707af29be926f41bb34cd2c85b5d947b4724c3b33d8}
\pessHexLine{5575dffcbda762e2c7a6c9abe354b3d740ca123fa99a9c7d02d2dd6df6aecd248b491c9c5f318f8dd82f0a117b12ebe015ba581c8c516a62f5a78fcbeb345d10a5370dcef3185c36167f2f2d47fe07504b03041400000008000000210018637e879b0a0000e12f000033000000757073747265616d2f5175616e74756d416c672f436f72652f426173652f54656e736f722f4365727469666965642e6c65616e}
\pessHexLine{d51acb6e23c7f13e5f51410e2237d4ec2e0f392ca0c4ca46711651fcd02b0741268664531cedbcb66728897e00861108b24fc921f6297010048803e49ebbf301fa077e49aafa353d6f522b25ce024bcd745755d7bbab7afae9b6f3324e96dc3f9f67d09bf461f86cf853f8703165fbcc4b5cd80d021093297096327ec9a6ae73c002e6a56c0a8b68ca38ec26de64ce60e83e83c09fb02865e0a53065e984fb63}
\pessHexLine{84f223c8707ee6070cf65fbddc7bef70cf757617d93ce6e90bb3161c312f74b69f3a4e184f1701731c3f4c629e218017658b703738775f457ee6248b312e03d5d9973167ee2f9031f75d2f63ee31027b7ca9c978284937f01ac48f50c298d3b33fe9245e00769e6effc8f931bc8a2e3dee23f0762275ea47e790094048380a3fc952c791983415c53cf402ff6354e5259b64a83550882c35935ee6c7d100bc68}
\pessHexLine{aa4811e6424915278c7b254439e7674b17e008cd33613cf3673e2de2050b041066f35390e68089c7f912977392f91285f10248026fc2421665808c23dd78c1270c429679532ff35c61cb141946c61c27f24296a2a3304b4f0e3116c16f781cb1c96bc61d4728668cab7d1242042f60f5fb3f7d66e3be67547122348173713489c364910934b3dcd3ed6d382aa814e299e16d7bc619abd1ab0bc8b37281299b69}
\pessHexLine{a3f4ee6e9197f2dad0fb7031f63130c27e1f416eda40220479e100fe6b04e985f01309b78380f14c094838bd5ffbc118cd2387dc025785a91a96eae7719dbe243d5e8abf00fc0a4e8beb907e4672b101dcddca77f66684d6c2f79be23bfe8cc24570d6779c774e530c8b33276061e8c12466a3b5f528795a57973d24a8b5d18ea395ab31a1412f39dc4e1ddc9aaa57a8d065023435f05950d6985c64e42549b0}
\pessHexLine{7c409df57c84f81546756f081f553452d0a40f3b38003d0a9dbd370bffd24d9761087edf7d0e4f08a06666281d57c853956344080f29ccb52d8c70f7a53d12d50b96f38d1406b0244393a4d752ac25594444044583cdff0072699544e2f74ca69a97320551eef182ed3166fb145e33e4552d9dc5620b9cc41cf364124753cace3a311970917e0abac3c10d44ed11f875df7829bd2e494241a62aba16567a5a59}
\pessHexLine{df2ebbce70d28f321e835fab13a4dbf6788648e3e568821b610a73e499fcaacc06c27cff2f41dbcf18a59380cd32980fc07ec5342540e68d76e80f54d46d8a6632976464ee5d32986f21b3dfffb3571b003be82dabdbbfd7c7c00e295ceb55a455a9bfd5b7dfcd9f0f603e5c7dfb0f35c3ae3d34fedc4ac152c5ab9b3f286e25a339cf051b86b44c88ce10d10339817f66e848da93383ae7bbfcdcd6f907f848}
\pessHexLine{9685f973e446059ca57d5909ce25292e4d17c568d0683a429f081352ce959fcd89c0a7484200162da868a0bc1f331e6be536400d07800023823cd399c3da791e7cd3587dfeb59d12f0158d2606e9f1897814a3da8a93b9179d338dfb16fb41c76e203851a0f8dc41d330db4dd5e9d8dc8ddafd28625c0ddaeabfbbdd5ad70477375beb9941ac85f5dd1750d8c4a96cb9ddcadfb7f29d38c7502c3db187d4d205}
\pessHexLine{9be5f3da028fb99bf7bb16d95a7795add66594420a0aec2804db978627150d77152e5d4cd6ba5c8d7ba1ebb1682a7eea6a7b53f717086d58f473efcaf44df1250ae8716493635f842d2936410c7b97733fcd98aaffdf3965d7499cb233b03a01a2a7487f72008728fb8142fa4cfabed86fca1a39404dc934579e39d4715052a1a6ea8a7ae940c091bd7f8719773f71b3783f8121cc16111a6bcaae61e7672056}
\pessHexLine{166fa23a93ebc9f7a1292db52c32d07369d4c6f240324934c9d98b3a61b083c7392dbba554b194c53ae6e436b9ac5a53187d2ebb3932b717550cbcad0d6cdc42fa0360d9456559ee2c0ebda68b71ba44f050d02c3485d6f6f4681e8119bb563166a7a22193fecd945db9ee2d26813f655e7448d1a31b352c82361b97ec603972c0bcc04ddff08cf672e8a5f3f80a7acf447ffee73eacbefc1b16447f94b61968}
\pessHexLine{0ee52b71f611792c8f439565b0704db1d64d17e108e33862e7963b8fc8a1d3377aa24caa4f7584a86ae0393e916763f986fe7b5af6e8b37c13e819dec846d203e1dfdfc0a17c1ce45b6e9bc7294174f6154409fe5591702ebe9934983acd12aaa0ad710f2d5cb9683eadb095615177d93261427924f288de06b64aa996c2bf243f67e8fecc9e94aac3b0112acfd927b53b25db14612d7e858d7e3e521c095fc1}
\pessHexLine{45651597c4572d1d91cec2330ad5c67e288f561b4ba5e6f664467d4e6b301ee8046482f0b02925e51b72a53112edd401451c86734398af858e31df980c74d9d3ba7c75b710920e24d9fcb4638d7da6dc0eaa1d279eed27233fbaa03df692aa60f4066a1f4458d8fd5d8a9b35b5782a7b17f890ad15e5d51c5185ef699d78790ceb8e8cb67b6cd4a24c2f8111bafaf22f52fbabdbefccc640834aa7561726452a}
\pessHexLine{f43195fe8c481da2108a697a2c376b42c6bc85d2183942df6e9b729e45bf44d0bff46733c669e8538964067483d4a59481606250a476b62976716dbb0a2b575a0f75f45a7388fde8c558a50db177dfcae461f3116d5355a64f69cb357f69ff765162a9727aea9b8ebfa12bcbb1a5998b07ad924ec7d9ebdb947b9b6aed7f51f4add534a86f3aefab8f1f1b396cbb6b0e244be8cbe3256d647e8ea961ca9f125a}
\pessHexLine{7c167ac7f85ae25668fda466dcb86979a2c54b7feb65dc9749b7279f5dcea4ca8b58c252f2a448ee266db37a8312ec2b3fb6d95f7df5cdea8bafa514e5e9436a64751cc833b763cad8c7b4100265f6cc09cd9c146728769428210b47ea4bd7bb3c5ee076359b0d404da6384c8182e5ccc511f7a25466132fa30591f2eaabbf96e929d5e88ca9460b04b0c41a87625c978fb550aff597ad9c1d8d270a3546ba34}
\pessHexLine{052816da5a229c33b8b2ba9a1fe3ff134387423e87a02c50e4235f8720c53af59f66eee197d28f5a7d539e9c2abac750075b5f8214bfbab403ef14457e388fbebf4f377cd1e94cc0f75275cf878b0d332e9982b030d0c0c70c7b21b22c8e6176bd1019b672e6f9434a189275dd7ab4866b1e00a69634c7057b98dd97d576032b211cae9c0988d7ec2a06ac00175e601d0f1082cf6a0e081645638dfe8fecef40}
\pessHexLine{d55b159654de075a31e64e0155c6338f76df2b3f65588d741fb939c52aafb55ac18dbdfbb065b31df4ed0e684ab9adef6a363bca40dd94d57f5ab6807bc73949422439f211dddadda75ba3b0314a5501d3c4869a774cff64e114dfcb872dea2648db69cbb129f224b0f64355e9a9c1a13933d1e6b2a0a5953464bf70322347f7450b5a5e8a4611dd22b72f746c1fcfc8f1035a6150614b0c97181063f739a491}
\pessHexLine{e6ab3b7731df5e2db6479b60483e45b6f4a3f3f5eec4a8cc954777d39598ba802b7c74386901c83f033541946fc3d8156c696b706d962a8543f52bdc490b58cdbd98e6e2b4ad3c7df802b5d02e96641f40ed5e6862a7a384ed2a5ecb74ea8ad8f5cad732a56a19bb7101bba64336efa475f78a8eb553b521345e2a6a81dca987dcd087bbbd78adab450fa2325585345e2cb254292a0fb301d45eae280f5e882b}
\pessHexLine{4746ec93fa5b17355843a381aae4b4713da8dbacf305b9f32e982a648cba9aeb0afd75fc567c306fbfa966951277b7c5428290457aad77c67a5d753967a7630aae6baf883d82491ef0ae61c530e58b0be6c05ea99cf46dcc70a2c76e36be76a52aabb291b4754ab70e1e2da3f4ff2b7728e88a98d3e4cd4da2e671b2b6b0edecf6bb57ead0d606023b6d3b7b3908eda3facaf9260ddab7ab09f23f504b030414}
\pessHexLine{000000080000002100ed6c6ddec8030000700c000032000000757073747265616d2f5175616e74756d416c672f436f72652f426173652f54656e736f722f4d657461646174612e6c65616eb556cd6ee44410bef75314e230e364c759e6c02152244214c44a21ca9288cb2a443d764da685dd36dded640c42420845fb02f02adc7981bcc33e09d53f1ef7ec98784596398cdcf5fbd557d5651fccd84955b74adc}
\pessHexLine{ae0c4cb304e62fe79fc3eb26c733e4750ac745014ea941a146758779cabec502b9c61c1a99a382e39a672b8479fa120a91a1d4085c438e3a53624156428221fd52140867af4e4ecf2f4f5376dc9855a5f4e126175c212fd9ec80b1b2ca9b021913655d2943065c9aa63c2e6ed35752984ecc0959a43aa914a65f12aaf4d27083e945a370d4f48ac0562a3d4165c45260ced8c1ec13f6297c8386e7dcf019bfe7}
\pessHexLine{0ac1383320516d5069c62e0a9e5161da66b2c43454b22d31eb0241c9e94c7f22e345e75f2b2a2c3370bfb24c641581d342de32b214a45db5da59d7367889d2401960a470a1b0e68ac255d2f6a16a544689297f0bf7c2ac00d79835862f88b63a32c53b91a3cc3075bc6accac9431c94bd4d4348c5861ec8e2b6123c0cf2548388477bffff14b6c6b1975dc92b09216becf089bb807b3195c6dd75a2d7d3d39d4}
\pessHexLine{e41e184b81e0e4b8ec88993ebea57c9bf8307ddd2c044d5c9924a47b18d449d21d32a0dfae6e5ac2be3738228b6a795ea99217e2274241a95207220db91f1ffc3971b19cbad506cb1b91af617fdfe9378284b12fde689aaa6b566059726a22de7c9422a636f306d2a0715715b9c0d7a258d0ac7d47ccdbd43b16472e286cdba55b48874310dae00a01f5b09d6717d4b2789f129fe42662f199ccc4c42471778e}
\pessHexLine{e0e96e3d0d90d775d1fe576c1e9920f557b4dda673f83e6e8fd36ef55338b030b5d7e2f4c746dc11ccb20491a49fc19e3518d0ccfdf8ba0a7691df5887e7c15fc7f09d471b4be470293d528af0025a3b6db6b6b52fa4b5ac2f5a0bfc1edec4885f405f5fa8c1fd5ffbc51176ea826ba1bbcd1ab22eda7e5b82df96055f60a181cbbcdf977eaf6c51e5a37d40a59e910297e6d2cd8f7fe985e7433813dac03937}
\pessHexLine{9ba1f481d7d07b249bebe5756d1ca2bf9101d12e8971729ae42de78e523fb39b96a6b83624fdfb2f7ac51a55817039b21597b7d4ee7eeb85ebff031a58f73007f56d626735601db41880eef3da7eef78843e90e3b5471a8db324e38fb33ddffdfa673ca374a4997442fbb8e71e9db423d273d4f93e634b8eec48872498d2f348cc0dd8f1a8e17e6d238f08bdee481652a20ac298ecc7b7937f239c75853d3e4c}
\pessHexLine{468877d1e94be1b7f7d6b43d4efaf3a49fffde2380d88b4521e756977a7dc7f9fff9564bc6924c3e34cbe4c93481902d029f8a3c9a1af676181e7b818f811c1cb28181a2614399bbbff82bd11ee30f4c6bf30f504b030414000000080000002100834dc9387b0b0000783e000031000000757073747265616d2f5175616e74756d416c672f436f72652f426173652f556e6974617279436972637569742e6c65}
\pessHexLine{616eed5b4f6fdcb815bfcfa760d14367b2b6369b430f2ebca8d771da05dc24bb4ef712a40647e2d86c29512129c7b341809e8a5edb8fd02fd17b3f4a3e491ff9288ad2481a8d337613a08b603d23918f8fbff7ff91f3f5e1ec54966bc5afae0d99a70bf2e4f1935f931faa8c9d335a26e44408e25e6aa29866ea8665c9ec472618d52c23559131454e4a9a5e33f224794c044f59a119a19a644ca78a2f61142f}
\pessHexLine{8881f72b2e1839fffef4ecf9c559323ba9ccb554fa28ac455e319acf0ebf9ecd72995582cd6665b5047a84e7a55406c6d1c254f989b84a4ea562c977c041f2c7821baad6a75ca51537f0a2d04655a9e1b29832fdc250c392e752e554f09f5936f38329ec7ae7f5769c7bc1de56ac48d9d67927692aabc2f0e22af9916959a994bd94526c9df79495e63a39bb2dd5d6a11b38ccbe3efcc5ec97e482e5309aa79a}
\pessHexLine{d02223343042e48a94d76bcd532a08888b8943c50435fc869114f7a767b3b31ba6d6442eadda500b114965ce345929993b8da0a9a980401aa148b401ae32b25cbb119e58327b055fccbab45a740b24ecbb2be019173f00654b05b5f3a4a2a9b09453a691eb5505bb0ecc0aba9615d07b8eccb21b56806af32215a08684dd963005c8e43455922c65c6993e20efaeadeae2b382da2de8aa74886a5652057ccc34}
\pessHexLine{20c8b5834a5a75a7f00e4602459656766309792e61f5254065e4612ab581550d53a56206c1e1dab15d1a6b62d60edc52605b2c165a5b8b66335932002d853f19f98e5fbd2819f0038605d36501789795a14be05e33d4d2d90d55dc3d796f01d4e488fc0efefec1e2f881bc47fcecd317ee133e8f26391580d700200c4738c951cde1397e77833e582d3a2467b720e60392c336336ae8e14a31068ec3ed02b8aa}
\pessHexLine{150c346a40251202607863ced80ae46014bf05678510c0e26d4c08eeabde09b2b89811f86fce8a1bae649133b7073f24f9be25884543b146b3561bc5ae40c8e0f28e8e815ead9cda5b7262a49f47a2751085170a3c2588a840bd93695a296527817aa1f659b362ce623c06a86f4e25750f0c4e755f29ab1e778242babd01612bec5341b5339017a593386c90242c2fcdda8f4ec380a020a7ed47dd79e4c8cd3c}
\pessHexLine{07c0c8bc765cc999e59acc93b7a82f1d06239eba0b2e1603a047388c4c47299c7310dea6cb7224485e09c34b80971b1e7b2967c7630ae9a69f5a8bfe9c0511c78e3b09600c7fb7fbadf07ba79b31f059194c06fb7798568afd26b85cc829c0d9002fa54f383010802713ccb8c910d5fa24e0e2dd672d02c7a10dc8f76f1008c656899cdd5051d938ea7d4e241a07b4cff07851bf3062ed829fe0e0ccd06eb2ca}
\pessHexLine{afb12915249e9d45e2a9470368d33058908f7ffba7559d1afd9de48b910a910af0276e6f76ef81f90063831e2274eae29d55c18c0106dac67c0bb4e1364c5d53486e217445fedc7d2d18a4c2e86b10a4544a052edea6597dbafb43058edf23b49269a5a7c3b34758de062e1c36c8c8383098e597ceaed1826328de7148f2211f50ac1434b5110e80e4aa8e8221b6e9cd180fa47085b94d8380df0b88fac5d5e2}
\pessHexLine{5376ba612a6e19173b12cc6bec5a75a82818f8a19f99977db00b601a1c93e5da6d2fc819f774d8174bbabb535eb2fa19c498b32fc377ed297c34ca665360a766f35555782b39feb6b54ea241e2e0f5a57fdf56f5898e6ed18a3d9160d6ae3c88241bd737cb26f4f4c7ffdfbed65055bd215eac82e5391d12ec257b7b19c2e45dccf541255dc33ba4a5235893634781b49dc6b6e40035c3e35097c5c9142c372c}
\pessHexLine{7a7bc47b26d51533286485b12d2e3cbc67322e9f5c7326320d160f2f45ab20fd95f61a2b5876c5d4b046c8954d802f9b24f5cbd2859635e25e3af6b735f35eec5329c6e1bc833abc42d15b6f0effa82d2eafa12635ae5970033533147f29552e212d24160e900108aca66be5b1d53ff627baae9e42aab4fe89a5f758aee25064e188fc9e8b2553e62764bd53b72eb60d40d483847da91db1b148c28edc8a88e2}
\pessHexLine{897d169b91ac0b676c9df854de1a5d0be0c2779c685f59e5166a7a520f8660b3e43088dbc64cc5b10631f45726321c9c0d7a196e33738868977ea123329fd7cffad1e963891c936fac0b58ae895a89c1351a738365b6acd28c3d268fa7d246973291380e3e26afdf4c258f516c22791c0c6e9167c3f47b0a9dcb9a38ead627543dde136fe776b3d80aab06f081540fff82d155ad3a73fba531b173fb6d20b146}
\pessHexLine{bee6e093ed203b6f48adecbb24f884968a0f61ea788a3a2bbbb2d5e22a56c38104d3b18831bd87a7564cc71c2100660d19bc99176f68a62627d17364b58b9c4f36e6a1e97adc883fa23a846a34a4017722f311b277e67f32fb11fc3e151810c23c0f69c88055cc13d7f68fb7de94d68bb692bbc85467743c3a63502c85299dc42e50b1053c373ab4611d4b46fe858d24fe31aabe27fb40b07affe7717d3d06cf}
\pessHexLine{9bdd3c18f2f1c9fe0b093c041a630ed0e3131eeca2476da85c9364c0f8a35cbab5b3011fe54891b93f87394600b69a7ed84caffd4f72aeb887411f700fdbd89f0bf0d361dda43eecdb5d887dfaeeb6712fea7e2f78eea6ed77870a6aa928375819bc0e30b9fbe6736bf696349347b5da8de81bf0c851e87b13e9b9f5f92fa9a242d83a6d5d187a0bc544218d3f342e95cc200ad4c78de69dacfdbce02b630f90}
\pessHexLine{eb03d461675f7afa1e964b45df91f796376c58ba0de0c7f8b0d46dcf0d3bef3f340d143e90f78ec6c0b8867e4d73ec10d60b6d9bb8025b5e81270939e2d24fb3745e0a8848be7e6971949ce54b96b983ce0806b1b1ec140231402d0a19d77f96dccd7d5a7f6c719534d57b7bb5e64593a1d5a28e94b74dad4383d4cb0fe46cb18e370b5bd50b47cdf32103589047c1f7b577d49e3f60253dc9d145739211ee29}
\pessHexLine{a08bf0d6b2e20a3c76b7a65fb29554be370a9954910d9b4aa786bfb47e60772fb2737ddeef74ba0d85d88520f1b60f1a1b8f286fa5d8808ee57e97f784ddda2620288c92ee94edd61e535cd3e20a529e314d181673b7438364fdd6864936b3e683a43b94178163f58ebcee5c9948f24a5cd6e3dff405955671b7a7b812177a6e17cd83afbc54a3f6c5507a14b8f3a9fc7ed9ab3b160d7ff8e4ab1687be09b295}
\pessHexLine{457f72b45f1643d7a37e1b3f8e98f4ad945daa0aa0b8a71c6b8f5b9e904b7914464636e21b19348855482a1afdeccf298c34549c3e4862e1961a18dcb0f12112c7e79b66447bf9945c6393cc5e138e4fc837362bac690e707a811498fbb214733f8ee6ff9afd3fd4ec09fe39a7be3e1d1dbea833a0f1412386e16e7b98a6fbab58c90caf4f621ba559ca6cbd635cf2a4494cd292192d97ed80bef77f6a91193e}
\pessHexLine{1af1db8992b107d9519ca8c56f3ffef55fb8a509695a8b779faa3d1cf3edc6ebdc9e4b27f69e936daf6c4e8ae62c9295a0c6b0628a9ac539dec3edad39f51a183729fdc34b5c60f5c158ba57b9eec0f93c507597b5060dc41e90cc078c633185e7c822f6c0762fd7b1114c55fa0e835eedef95c3ba60e9e8f1641ebdfade2b8fb5c68e28a7ed783cddb8ae185d38a65966ef784437c2966c2d8bcc5f5ab4a7ef}
\pessHexLine{bc68eef0bba5063b1f7d0954607f4f89c9fd213a21e07aa4b7d53a71bfc95eb6697e4563f1d6eeaa6cfc1321bc30823f842898762dd970a3146490830c34b9e19a2f45ebb64dac7a36fb6bd0aeafd4b6e1bab3ef1c7040e1c22a2e1602035fe1b863ff0294a920df102634238f1790957b27d5995f83b75c5fa654db9f1c21f7312d78fd9f7f135d2db5bfb96a17b4ba485e37f40e1a733cd8b84fd55c803db0}
\pessHexLine{7a9580482e5399e76f3ce9bbd2b2cc6e347d5cb788652fb105df1c2ad81f45c56a0c422fdb114ec342bb360b5909139e71fb8b324bce5ace4e71a6cd2dfe74cbd34276ece7f1362f260572f5acc04baebe13f72d5077fcb9efbd24169024489189e6b0cbcea760087925acbd816ddcbafbb2eeefa3f8d5c2e3b55be0eb08276ece7d96f299289ecdaa18b189cbe28f7fff076eff80b4e4322505ed41adeec87d}
\pessHexLine{f1b0f998ea714bb64d8d7f21d052db46ed37d075a3173bdeac6af1b1af1a7f4c5a9fb7a426c4ea5a3e63ddcb20b36173981aeb217d72ff1bf9ddea7f01504b030414000000080000002100b555bcd73e080000a823000039000000757073747265616d2f5175616e74756d416c672f436f72652f426173652f556e6974617279436972637569742f41646a6f696e742e6c65616ecd59cd8edb3610beeb29a6e8}
\pessHexLine{2176e055da1c7a309002ee621b1448d376dba2876061d0126db39048859476d7d9eeb50fd047ec9374863f12a5f5cfdad9040d82c436c9f9f9be99e1907c71969cab6aa3c56a5dc3281bc3cbaf5e7e03bf34397fc35995c2ac28c00e1ad0dc707dcdf334b9e4056786e7d0c89c6b98552c5b7378997e0585c8b8341c98819c9b4c8b05ce12126a1c5f8a82c39b1fce2fdefe7a9126b3a65e2b6da6ad2ef88db3}
\pessHexLine{32397b9124a5ca9b822749d52c501e88b252bac6794cd64d392b56e9b9d23cfd0e2d487f97a2667a732e74d6883abde4ac101f582d944cfc32860e7cdaa5c76afa95bf6fb8ccf8475898fe5cb08c975c1e56fe866d5453a77e2cbd2891915cc8553acbff54e211025eb39a1fa1ef27cdb2225e90bc38fb22f912ce9534b56eb21a750373ba0d2cb52a81df56c8b3a88b0db06b260ab6c04091e8e83527f20b2b}
\pessHexLine{c7fa6d92e402630d8c6a74c66185a6019339ac345a829186c0ea0d088ad58a0cc861813225b0ac6e580188e68ad7670593ab86ad900079cd3546eb8dd2790a9e17b2cf4ab063f9047261acb550318d6ef30216a80e239e26954cc8240c4cac31044dc932ad60a17281b398e6e4238ea141f55aab66b5b6196158c9a1466166a974e9984d7ec3014cb5a6b048658e7ccca69aeb5248142710377523010d440827}
\pessHexLine{606aa5d11bab3be755bd4e93642641592202d428f27d23345903a6a91070b4457711058d217564954309456505fa4583cf4ce2112480d1a514de2a08e8b12ce3c61066422eb9d628d8d2ca024d9695676874c5519ed2a9cd7289ce1bac1c3c8ea341662552c94c955553db98303cb3f989217506336751b06210288088c661622c3cde7caa48685dc533b1241cbcc7212e5240fb7cf17131db20833e5fa22c34}
\pessHexLine{30721a5e5b0553a0ff7f54392fc661c465038db94f6e3401fc33725ab7ad7523dbd7c2cd9a6b8e1208032cc4940206c350d6682d97d7422b493018b81158619b1a9d254f6b4f6f0979a3e3c8cadac4c4e823cf015760b0559a3b2cd1809e41e90ffde17ffffe077ade0e26785b676d4a7bc64ab6f169410a157a81bfb7594a6607b38cb7cb0b98c25da61a8ce929bc65f5bd35e0aeb0750ea6219a5cdd033bd1}
\pessHexLine{4e71a0330afd2cf8d5829ecea2df63529dd8712b00e0e21673218a028879ec33e76d1a2d1b097378f52d4613d31099908694180790e4a6c5c715339f5d65636a584461ee6b9b4b8250ff7643e7843d1d7251486ec1ae0fc013a0170576c0d10bec5bd6020aa341104712c6e371925c332d6c51b98be9de9193f76156b06d4f86de63e3a2c535e565ce97814dec70960ec761a19a6ead2cb151db546f01cc9595}
\pessHexLine{3ec1fbc97506612fb7c409bef492a17bb40746a7c9d3b2e9cc68e9f3e40ec14af7920ad357b80ef751ec10ac535401f197bf20759d4214a7a87628db579768965b1b36d2fdab7db6468b7b61e0db893fb0d33027707463d74de18dc03230eaef9207411f07ba8e5ce7f0b4aad3a52a72edd893fcb6a6b2d4940ded3e39a1117d4d0d7f6fe7f86d4ee40892a83787cdec1043644bd6c36c8eb46a71fbf9a17342}
\pessHexLine{e288ddbf1d06ac47a31ee5d68a71eabd88e3165e791b71b0020298be11a8b62d752b7c3ec4ebd24aab1c29c26dc06ed9b92bf84e5317fa5214244b2f0bfb95767bc720f682b853ac71d00bcfd6d8fff0a1e176da5fdf76aceef061eea5e81b7887733d5f13d430b1d0937773d2eebf92f5f6fbd590762a07738ab762ee2df9b129e0ee1281bfe42b5ccbf53d8c42a57840ed4f6107b80ce491c0baab70d104cf}
\pessHexLine{952b40ad441bec850bf638ce2d6c88a5fdff793c34b62208078f8295e8f43e8f2513c5f4f34ef63ab7565c523b243e50b3e6440d493558840eb14a7340493c5bbdb3b83b60232276f3d2114a245a5ad0df09f622c59c19a3b2abad5b5d7bbefdc4db9d27efe48e8622c39bda054730fe115b6027e78936c2565a88c8605e5a2b6fde913ba20d8ef9c4eb9c402a72db887a4d77ed210003f1d175ba35d3a5f81c}
\pessHexLine{0b4388e3f0078dc2e36f644bec1a05e4bb01dc9d8757701facc6bfa9ddc7ed3fb4e776bdd483f35ee11aac7621d5ab822f6b777bb5c3e7d120641f48b58bc7a95f4242234f0eae26fdede28f846d58571fa9bc55368964c1a31d6f975f45cb3905bb2bab541030a2e6e3d46ccab24f1da7ab26a8c24510dd866c4ee581d676340c243f01b256e2e3b175e6ec01a75778a24b371e3ecd0bb1acc34e34b7e9de21}
\pessHexLine{3522f95d4a0c983ba200f40969efafa2bca08fed5d9dfbadfbdade7c6d67ad9577641a9d9c4243fb7ac6475283dd36283f323a7c57d45395c6e461c3749413fd8eee615f07cf7b437d978fd53ca85f5b54c3ae462ea4c6672e34fde527e4d1470b38a1d4899ad6d3bd6dc5710f6d6bc4aead76cbf4e34ae013943c6fc413163d0753a56e76c224737ecbf39fb1c5c47617e6055b60f540d079657c8b4b9f776d}
\pessHexLine{12bd73c9c876ab6af9bdb467262bbadf431d74686495d995e31659fcd4dfe51f21c835ff9f68a3df720a9e9c64de56e67c79f3fd264d3cb5d9c483cebc3dffc45dec0ea67020c2fff15af7542fe4ce1e6f06538e3ac80d4118c882e33bf01eb1dbceb63d3e945c69f87ad82f4707383aaf1198f12aba76dab8b533bdea0e7207a69098680ac2448058421e26f771d9d4c57e7cc6e95503fb46764eaf65f414b4}
\pessHexLine{af5e0e667ef652d9eaf7f977753c3a83e2394025718f39eede9fdee0fcbd7efc36e35fe8a2c7d2f61d2fbc18b4efa1ee32d2dd2a458f597448cfd96ac5f509f7682d1fc36bc48327e5cf741170d2ede641e2a2a39f9dd0c595258d5e6bdd4d8d2d2cee0a3940b566c6b2e96224bcc4b63763322b1a6a416055a805b25dade9013de2cbdd8739c64ebf00fdff1277fadd6a60c547f3c0c45d77946e3fdada0c1f}
\pessHexLine{b7d59d1a3a5bf33f49b8cced3f7b5ec2ff03504b030414000000080000002100f4c44125680500006a1500003f000000757073747265616d2f5175616e74756d416c672f436f72652f426173652f556e6974617279436972637569742f41646a6f696e742f44657074682e6c65616eed58cd6e1b3710beef534cd18bb691d7810f3d087000d576da006e9a3a2d7a080281de1d492c76c935c995ad26017a2a72}
\pessHexLine{6d1fd14fd2e1cffe68255992ebdcaa83b4e4723ececc371ccee8f8283a93e552f1d9dcc0208de1e4f9c9b7f07395e125b23281719e837ba941a146b5c02c89ae3047a631834a64a8605cb2748e70923c879ca7283402d390a14e15bfa6555c80a1f7539e235cbe3abb78fdf62289c695994ba547cd5ef00bb2223a3a8ea24266558e515456d78407bc28a532b48e095315e37c969c4985c977a441f2abe086a9}
\pessHexLine{e5195769c54d32ce7e975c9828883052fecb891dbacb5bbca950a4b853ee1c4b334f2eee4a1545c7475f455f03cd20b95aa44b722bbd043985190a54cc907f99575f47919384d233c50c978258bba9384d0083ac527e8ea6fcc3542a40220f586a2a464c6399b3140b14c6b2bc40a56936e011867626184e93ba2a08536450ce979aa7640ce9c6b5d3044aa668027328d81d2f58e26815ac404da1825dab7b2e}
\pessHexLine{8d8414a92ccacab06b8a168da9d5338a164c7137f341cb4aa5f83d19ae81246768fcf308ecef8f32c3fc53bdea27c5d2bc59578f46e09ffc5a0a33c5c95708391605231758abf137a9323df1cefe90ca8a8c1ac16b66083b674b59d96130e3d28fdda24f11d067d0787a0457e875492e16e4391824375e6a45f9150563b8ffeb1fbb57ecc16ead2a8474c935c9af3a6c3b0a7835e318461ea66b1838cc38c105}
\pessHexLine{cb2b1b434e391f3d8deea74eae562029e8884e2be144e1f485fb7d10204e284660740ad74b42e222ab1c997e6fb8e5664ed31f41f0dcc2a969ee86a9141a04de199b6f0cf039bd0c8aa4732666d8b3c4adfaf822a1d07462bb8c82494053b7f06ec3d209010d69dba1f3b7b57a62550a43b2c80ddf0710bca393430730a3d9a28009a1f7e2890ba76c7df87d487946280fe4eeac39d52cc521115d21cbf91f61}
\pessHexLine{b61bf09bc27a5304797cbffa7c8f58dcba473f16fd36e74f19de74954c3d4923b8fffce7e1a72d60d09270362eed68bbdbc2c118d6c2812127d5a7c402c7491a32f8a6c8ea79a43e34003def5b240220396ff7e1494587106a0dad836ab7b17512e845e39abdf51e8fb2d9bdb4d756e282fc6261af89552fd4f8de1381f6b50cd158da24099e054bbaa9c2b1eebe68d29fc43698ec935b6513438e53e3cb18f7}
\pessHexLine{f8ea073fa0dfb5e4b2cb434ef020f73c6b426227b855ee91e1b697fb2d7ed7f5cf3ae27b0138eb3b089d5cea1d3bac3d3b6cb2e27b470316b6146cca0bb896d9d267f7401df74c37a5438fb3378da49b6b874dd1b183592a455a229e9ee6f800f043698e57782643607038d9f10ad78347901d3fc43669d5619b1b579bda82120df756b78caf12d35df3cdfe67c5c23dfaacacecb94fe0dbdd36c73d9f0793a9}
\pessHexLine{40bfc3ec8d92368d51babaa620d6064bcaaaa48971cffe91a2d30e36a59fd5e266e08a0e397d295ce9e5b66865f670d2c06deae4e2c659f44449b1e38dddd782d5ba953fccdbfb5c0b167f5b62bafffcb7b760b80f54d7e2cd846d2dfad64bff61cd575def69f20c4841bdcebba63cb4f474ca433f7c5909779725b69b21b0e93050fe40e568a3a860a99267b635b4edd2c62c493de1118c7dc31688ebd4d484}
\pessHexLine{60d23917337f33d685af6eba38d78b5bad72a4039af53acb04a8550b8db72f6033369ba19a6cf0da23eb9810456d1953f7323bab98ffcbe6165210d402ff6be1ccca9298aeb56a3ae864dc99ef5ab9563baf729178ada003fb34d5f32099d9eba4834b078b629ed38618079750f252cba7f548e79f820d3ed9da51f4bce214fb124e914e81ad6ea9abfe7a337f94fbd9fda074fe90defd8313ea7aabdd72731f}
\pessHexLine{bc7ed1ac42ac2ae17a04a3a467ac6e0842a19f328dbe5f6bbb867eccb469b47b7a3a0b9cd4ba535bb94e8875c522caa1eeeb81bfb6fe05504b030414000000080000002100adb4010d5d0500001213000043000000757073747265616d2f5175616e74756d416c672f436f72652f426173652f556e6974617279436972637569742f41646a6f696e742f5265736f75726365732e6c65616eed58cb6e1b3714dd}
\pessHexLine{cf57dca21b0991c781175da87000d548da006e9a3829ba0802819ab9925870c831c9b1ad3c80ac8a6cdb4fe8a7f94b7af998a7242b46d2559b85359cb9ef17cfcdf15172a6ca8de6abb585513686938727dfc18b2ac77364650a3321c07f34a0d1a0bec23c4d2e50203398432573d4302b59b64638491f82e0194a83c00ce46832cd1744c52558fabee402e1fce9d9e3672f1fa7c9acb26ba5cdb4d105af9015}
\pessHexLine{c9d17192142aaf042649592d481ef0a254da121d93b62a6662959e298de90f6441faabe496e9cd19d759c56d3acb7f575cda24b23032fedf63bbaf96977859a1ccf020df2ccb54252d97abf4028daa7486cf951249727cf44df22dd4ef80e431cb9534b0541a58662b2660851235b3147616bc822ce83749327339ecf352c696945bbbd6aa5aade9fb156a436294141b604b4be9e516b881522bcabdd7e46836}
\pessHexLine{49d42749cc15255ce640eee90d892805cbb04069537845796779ce3d4d41495ea050d74e1e7335412e1749c9342b90347def54654c4a65c1546529368dbd069cde1bcc2a6fb4c182e2c633325c91a4e861eaab479230431589dde00e3297482533559495650b2a4a8399139b24574c73ffe65d50fb2305927430bd421b9ea7e07e7f56398a0f35d52f9a65a2a1ab4f53084f8196aa59f32b62058145c162a0f1}
\pessHexLine{37a57333a76769cf94b1f0ce679e789f314bf205dba8ca1da32be7e1ec893e2440ff46d74e02519c73621ff5fdec59deb72e481e8f611ac474ed012f739cb6669d463da94be1b2929e024e1ff9df966e9c9aaa80e9292c362495cbbcf2710df2e09adb35bd7e0f920bc7ab97c21f3357c1126faccb36d5da9a3e7aa300b235932b1c58e7a9de3f4a0d5e7ab6bea1f3c8aaafe13551b4b19d90e4890f93f362ee}
\pessHexLine{b4c62319ed8f6f222bde506dbbb2a5b74501739239c81e97de9ebaa35b252198d4e0c237406ccf29c40973814cf0b7f16db7c47615d28eb48d837cab9934d489146be84e0818a597a150f60b1fc3ed1f7f3d889eee61deaf3f1a40e37fe9e33d85db4f1fef5fb5510491c4823d77a7fd0189d53aa99963fc3dd730d84ef038ad4742a7342233401bbe513700a9a1892bd0baa14832026bf4f8fe7d69626db43e}
\pessHexLine{d6d572d8cfba290765b6e56aade32e775b676bea0ed176ab366637ddcaf36896ebd9d01a23d7406f51ab563ab5fea6283c83cfacffd33034f5e21e3c916b5e814b1bc0857f7cfa5338d0efd600381409cfb82b0c0f9aac1f94e16cb8bb707aa5e3c8bb8a820d9d61d81944c1bd49eddfc45d85731a309366cabcf151c1c2e1a5e6fe8485ca376120c640f2901377650a816218c2e70da77fd71e736e0218f83f}
\pessHexLine{d0a1a8ad07490eaca0e5c1ac36d8fd9874696e3ffe7dd83f27e8b327d050ba63deed9bbbbe9c3bd21495886e10febec1fcb956ae7fa94f095e81b158d26ca09163fd7378a464bbc3ae9cf7afd791bf13d5f289f437bd57d1f27c467a475ea9e71b3761a0276af94e820f0f376775cb7f288e9ebc5726b79ffe0c564c7a26ed0eee002aec8667933a949dba720f04206aec60c88d009e5f3750c3c5b20335c2f1}
\pessHexLine{4925fdc44d1d0e9de7b89cc4fcdc81425cca0b966975e676070774774e08da138e605623f606f27bec56c3f77a5d8859e8a276582b91879dc2ad6ded4251573410cc8ebb598043395bad500f50d0fdafcc28bfbd316b187bf0c2fc8fc0aeb06b7d21f062b458f12c2c7f9d6d269d75de77ddd8c25efd28a7f502d8b27f29fa1aa52b379b3b12a949a81339a9c2711d0cbf6d7ed55874f6b51dd1d88b4507f108}
\pessHexLine{5bf0570d87f2aaf707a4c68bb59ed08fc389dadf935abddbd6d5b090f91d7cefb2b335b21b991e525ac2872127311711fc65cc6080e92dc81c26bc9d679d9aef7cf74cdb6169d9daeae872252873ffe78eff1bf807504b03041400000008000000210070264edbdb0300009d0c000038000000757073747265616d2f5175616e74756d416c672f436f72652f426173652f556e6974617279436972637569742f}
\pessHexLine{42696e6172792e6c65616ecd564d6f1b3710bdf3574cd143a5205aa73ef420c04054c1280c38491bbba7c010b8bb238905975cf343961ae4bf67f8b12bc9b22db54501fb20c8d470e6cd7b8f439e8dd854b71b23164b07836a08e7efce7f813f7c8dd7c8db02265242fcd182418b668575c13ea3446eb106af6a34306979b544382fde8114152a8bc02dd4682b234a8a120a1cfd3e1712e1fa6a7af9f1e6b260}
\pessHexLine{13ef96dad8715f0b6e91376c74c658a36b2f91b1d697940f44d36ae3288e2be79b895c14536db0f89510147f2ae1b8d94c85a9bc70a7ecf88dbb7e5bf1190575b0667903a7664f29732cfc5fd5b8e61bed5d7123168a3b6fa8ffb3d10fec479854ce7309f7be146e542504d07067886a1bb82d85a23a50696d6afaead03276bb14165aa3ffc2ca09ad00d72dc96769035704c120afc30e659df195238d72e29f}
\pessHexLine{6c4abdcea231294a43d9693d9791bc44690bb872402578085f227d888a40ae043ebc8507e196a03415c5ca3b5e92ecb842e59836d0a26984b50193d360378a765bf137465c865a0cd5c85791bb60230ed4925821014a60696b116da2788396ac87bb7c3e528a29ad2addb419864d7430b6e246c495af8b40188c2168f641d728bfc1576d7825e3eaa7f8ad5b7f10357536868fdc7d0bf28ce032f11afdcd9350}
\pessHexLine{ed726323195b222b4e30e25a29162354b5a06e8572b8a0d3d3114a2dbdff423a698b77908d5ce33cf3fe212663407f8352937863d86f155223197a0ca4d0cc4c6faa22dac842ec6458f4c07e97c463431a1532da700803542b61b40a8b30cef9a0cb5f5c117a43bd3b1e081de6880ce913a9cc1da94df577cac1f8821dc414269d8f67b15e855f2fefbd587569220145a67707e63069724b5a24d246db3311ad}
\pessHexLine{191c1b94dad1835b11265b8420d402f43cdabe1771efc0ada34a591b894dc3f7d499e1fd2ca77aed42250a77c1ef11091739cfff2856728399cbc7aa25a9da7cdd24c5d22809538304a543433259bcf794470491e8846b2be2683850c8efb13fdb138c72243ae6c25817c68356f52b552c612c0872c6397c493f18a4a01762de749da4c4cf078e2fa0dc50b057732debc703c93cc01702354b12dfd10aae6914}
\pessHexLine{1e58c7efffdf9d9459e325cc7ab84f1925036cb623f0e9438f4deb367070740d5d4f7479441f893a5886a2b6f7e6cefc3dd9377d9ac1c1f541709fbc3e8649c59d2be4b1118e18e0e01ea06c3d8e3d87fe076ff666dc45d60d83c1cfdba3f1cc883fc52c1de8ec98b7273b452bbc4b6a4ff2ebb28d2f8386574643a9e9351a0545de8d8d301824baa7ee03dd35e055b5e46a41efda7f648158741a5e7383f010}
\pessHexLine{21666e685d2d86af7ef40fb6d023f200f5c82c39725b1cd7bc2fd98f0946cfa0f8f1c2ebed3b504b030414000000080000002100989e4786b9060000b61f00003f000000757073747265616d2f5175616e74756d416c672f436f72652f426173652f556e6974617279436972637569742f42696e6172792f4d6964646c652e6c65616eed994b6f1c370c80eff32b58f4d05dc49e0439f4e0c6056cd72902b879}
\pessHexLine{bae821300ced0c7757c18c349134b6b741ae3917fd03b9b6fd59fe25a51ef3dc87671d376880e4905d4b1445911f29cabebf1b1dc962a1f86c6e60948ce1e18387dfc38b32c51364450c0759066e5283428dea02d3387a8919328d299422450507054be6080fe30790f1048546601a52d489e21392e2020ccd4f798670f2e4e8f8e9abe3383a28cd5c2abd57ef05a7c8f268f77e14e5322d338ca2a29c903ee0}
\pessHexLine{7921952139264c991f64b3f8482a8c0fc982f857c10d538b23ae92929bf8900bfa290a2b18d9fedfad7a3e5f689eb0ecc675276c214b1387b9f838279fa45cccb65d485e6713ccb658f98acf0433a5225fdedffd26fa169e32c32f10f00a93d27029802949310426688c6b43ba2161420a7b30c8799a66366e98a551744a210c23581d8198c864c20c6a176149a4902f03317e214c70cefd162c53c8d2455458}
\pessHexLine{9284e9e88fe1b4ad20c3291d8f96b53459020df3307145b2c4de4e641ab3fc7e0a7312d2c4a691257199ee38454282c04b10de03d2ae67893dcb853585eb880ba308bcc4026e29142c474d6463dbc55d0648488a44e64569d88474694cac57adb777e16999a3227c991b0339a53ca004723e6650047a76599a923b344d1aca2e96c5409b07f2539cc2c4c1f98b3be1134ab72b1859e7fcc653330f07f7dfb99b}
\pessHexLine{dcb3311efb0fd8db8f00f8344c3d826621794d8461cc285ffdd77b6d85fe144f6a9ba5a0b4ee194b2ebda002c053f22127f7130697b289a25e6883b96e1f29c33c67cb873ae7e28d751e8566cdf1aa83d189001e97c279357ed22c5b76d44a45a4621f260beb181b704f9aa74c53c4697cb2384f2889b49b3ac4296515edeee4da2e7cf4c38fce965adc29a9e5bdca550b0034e52fbc5e3278a7b5e34e5bdd19}
\pessHexLine{306f9dd50132c719f3d17935e764958dc1a2f17a8556088b59d8d504fc04179212a19530139bfc64c326e6fc163704c5d176fde11ff779394765fd682485c9797b58645c48de7cb772458b8fd56b5bb0b64f5848cd2d280e59e9669afa96c999fb749564930f9e072debdce042b50a53de5972af253876ee5a12686bed8a77bd1a927ddf6d73fdf1afe5886d28123165ee8ecf01fb2f993331c3a1516a5410dc}
\pessHexLine{e7414529a6d296fabe8a8af722e3a661f7fae3dfed587b3bd66523002b8a6c615d15e3957123784545b59bf11b0e3d8e6b78823da3448a993a5033a7d51ec56e36f6103debdc410d409dcba781a812d85ce42a82cead5267c5bb6128bd875155d82d2cf5a20ab19598dea43ab8811c61cf4fd5cb1ca4697b6bb7e518f683e01aa9ceea25449a42db0fe0ad81db6fbe471baaa817e2fac49cf542eac96a629a4b}
\pessHexLine{2a28a14171b581eef20c0df65a93419175ba3f21b4ed64bfb3d852bb6383d32c5a11d920b3ae0e8deb627327d1ec6c5387b3b2687d2d1c10f9339a6a5d8eb6a1acfad3b4b91e2fa9dc834c92b2b0fd0af5a209d74827eadd0da1018d3a0d686897ad68dd2f2fa1d2bf3dea867fdbeb23f49da1996fde0d21bea3305f77f9f1db72c2e9a1b6eeca19c7f5f99e67d4d8e6d41ec499d7aefce3a2a16768711d57e6}
\pessHexLine{acb1a6d138e89edb60637d0556f9dbef14b6c9914baef01cdf2e5d40bcbeb6d434f31c1dbbd712ba174c624adbf5fa47842749747158fd72b99cd3e3d73f7cd485151b546d2c49521cb68e08ef66eeb5b5073fd3e72f32c5ec3dbcf34f193bfacc7df3e3fd5ab4a2fe2cf772910fbe4c1734d07ded80df3a6c7643d86f0361c5fd276c7b87b4b9e6cabd74bbc9d0a4f34d98b59c59e5d73679e5e00b612f2aeb}
\pessHexLine{421ba2bb00b90e960c0d60fa37ad218fe1f2e55576bc7bdee5ebdc2d3db52b3d3ec371db889af7c4ff13b7512fc5da565acbc671e3146a415c385b235505093d705759733fde1683cee6be2de81a1055fd70d0dd0aa1131dbed71ae242d5a258f8876607325be9de9676382f33c3a9d14fe8c5792bea8ea4365fa1eb42677dd261ce0d54c8a94b787dfde10f90d313ba7d5a81a79badf1e9cee094df71a66dd6}
\pessHexLine{767623259dca146049b140ba5945b22058ada85ef9641a60e84f588426f72b263526ce291d4efcc867a94d61f35e6daae2b4a236f905775c9b52a7d4ff41c2d729b7d76e5a2ae67fd54dcccd84f3f1d6dcb1acb48f88e3cf0b208c6ae3f7e0256a592abad09d113022b81c6d5d14edaf95fefca2e85d722dd487ae1ea901aa0d923dce5707cc56cba1056658954b91ca1ad5634a23ee7ec38f2c9903bd2631b1}
\pessHexLine{4f4ea7ee5645ee85bd513f27685399947a38655f526d6c7c09fe943dac56892cf1d48fc9ddb39471814cf1df899bd665a9423ce8cd2bb36d51aa16ebc74ae6c75f2fcf6540d678a88bc83aa11e24ebbdbd252c147bf7df86bf3bfe0b504b030414000000080000002100fe5ad809440b0000a636000046000000757073747265616d2f5175616e74756d416c672f436f72652f426173652f556e697461727943}
\pessHexLine{6972637569742f42696e6172792f4d6964646c652f4d61747269782e6c65616eed5b4f6fdcb815bfeb53b0e865a61d2b890f3db89db48e91b4019c4d9a64770f812b68461c9b85442a14657b1aeca52d1639b6408f0572ed7e81f6de6f527f923ef29112a991e69fbd6e5ad4089c19897c7ceff7fe93f48383e844944bc9ce2f1419cdc7e4f0e1e14fc8afeb8c9ed2b48cc9719e13f3b2229256545ed22c8e5e}
\pessHexLine{d39ca615cd48cd332ac97199ce2f28398c1f929ccd29af28492b92d16a2ed90c46314e14bc5fb09c92d3e7274fbf78f3348e8e6b75216475d4ac45ded2b4880e1e445121b23aa75154d633a04758510aa9605cca555d1ce7e7f18990347e021cc45f72a652b93c61725e33153f611cbec52f589601812de6bf056e858c4fa8546cc168363ce74bc5f2f819e3afc45564dfa680cdee5ced3579e3acd374296a15}
\pessHexLine{db77f1d30280cf183f8f5f9654a64ac85d29bc011dcf15137ce3c4150cfb2778005aa16036abe2e3b2a43c8ba207073f887e48de6a43a96166912ac9ae8958109e2a764909bda6f35a33445229c0f0484a0a83281816cd81809e2a692ee6a902a3b3b3ae84cce0a94a19af08032b1660cdb07a4e84058608344f101e6cd9d0aaa254d39fc3703064fd9265942ba6966ef05c14654e95e68a550a700e78898d19}
\pessHexLine{f3b4a015b8060d5008b40b8304d7b46a95ce607665218f4ac92e410c70a205295326c9879c2ed4d72c5317e88ef8f1887c91aa6f22023f233d001e00c26474487e439a09e33119a17f7b6f5b22f0fa680a244696cb37ec1cb0ab41bbefeb1920f61c7cfcfae9fb9a5de21ab8f28f030a71b52c0a64a39422f3464f70dc781cca04ba05fc7ca910bffd25b4f87baf3d8ab0bca1702730b4cc38287cde878009a1}
\pessHexLine{594109498c7be0ca6951a46019da1d69967c9ec8e1a0d1ccf83506ba2604914dac024a65ce940907162b20660535ac5b162d36f1233245af302f2d6b53325bc2ec45cde9b5829c03ea82af922e18a79aed38cdb21388571519c11833d5e8944c1f939f27637c6a68058f1da17ffe835ca41050202ad4103d60396b28366eb61197ba4f492b56d2e8ef32cd6bea2c624fbca24d10919116789e56ea38cb7ca368}
\pessHexLine{a4461af38b949f37dcdca9fe3669703387e318b022d3cd16e1afe94bf04a54cc248c4d027804c8368c2167a9b2c660a6cb2bf2ae6ff144cf3beb0c36968409070cc9cf863376fe94672ce5263a243a4e180a3d31a4d0735b4f2623ae1ff8bedb092ee300ae404e1f978e8d185e19e7dbf31a68a8a1d612ab442d212bee440d9d3c24969665be34ae0d1e6f9ed06b00d9021d2b99f2aab1edb9e0e7f2589e9bf1}
\pessHexLine{5a7d06fe7130aa779c11dd8e23abaf51180cf42658fe17060a4874da083a25c6671427d631f89f0c136bf9da294a9889b70b138173df419cf084d9c7775b8fed277777debbc92bbbb5148a9900890aea7abf945b574ad942c8d403b6100a30c41a682079f45b8ba13526371f3fded2cfe3ca756bfffafb5f9b52a841b8a22a2e689198ae252e4a092f1957529042c720fd55cc748b446e3efd0da19b9064422a}
\pessHexLine{e8606e3e7da7097a548ab4041aed546317265a557ae4aa2e804ae46208f125c442ab5f3a64c3f36dbfe036c039f7c2a5614ccd1722cf7a56f0079910d43e213ffbe963220a7a9e76adc49a476243c86e5652ba98622be6edba059cebecf2883454eed8429cb1de7cfc0319b0e7895d6f1f7b9eb68c3b5394f4924ae530dd5497a3741b0a73b706a6dc1debfcc2b30efbbc5dd8880e34d1455a9edb18f52ccd2b}
\pessHexLine{1ad39c150689ae7f75e668ad2dbde4a193c0cdb77f2283e56298687c8dae046edffea6bec25bc1cf3c7296fdc09913b148e063b8e8be66e66925cc956ec19a434e4ac6d6d81b9493005f08439e86a0295ee41087a201adeca3135f236bf5b1523ab41874d2ea3a3db5e6db6a633b5ddca526faf5d0897bb8b55550ae6eb1d7b060b21ada71883cabd63b5e82675b6d3ea80b26b3cf650be2d0af38bf9f7a1831}
\pessHexLine{b40019e1cdba37dffec50eb62c4d1b106db0852f9592f55ceffa7a2e63f3b0ab0bb6d8eff355614aa998f1dfea2c7289843a7b2da4dbf89852e01984db6669a25d7b8f9c3269f0e9146f1b4dd3ccc7e0e10a6a4e5f7e06adf780a4019fcfb76dbbbd62db5a454729ea4adc87d0c66627d620416a63b63b490d8cee2875e0276c637fd1d34b58a0ad8d6fea3cacf9f48cee1d8feed0dd68e81dea9434dcd73874}
\pessHexLine{c663b7d7d0f1edaa9e3560f83e1a64039df076da94f07282299b9d3bde8a0866c2b6f16098ebe97b80cb761d9d1a7ccb06ddc96a106bbe80c59450832e078cc3150166f9b3ff478b7b8c168dd4f7172d56c45e131b5eae6e148ed605918d11a171622f829075d1c0ee2d460f0e0e88ed8dca3c9d1b5fc263cad912cf309bc34d3df1c01c46ba935473a4c99b93ccc83e866fb239d62cdd197f789c490e1eb883}
\pessHexLine{71ac11ebe0143311fc89570025b61a32f41343dfa0f1e11c8acc0a0ab85fc2ff2f4446f36fc80721d3796e9ebe349ff0398edfa9ec9c896c090fc2f355824bda459cf2060a9f35c79bf3940bcee669fecac11ee726e6b902555c9d6a6f9a8bbc2ef8e9f0695b33dcaa1127bcd8ea044e5cbd36168c735eaf3d901b517ec9a4e0c6428e1c00f1730e6651eae3701d12dba239546000b7c6751cfb2a251eed716b}
\pessHexLine{e7fda79b161968e19ccc63f3f9b53de6dc30bd05741260359ef83080c0d3a6af037e87d91de4adcb0fd9c0865bf747ad046cd10a49a6a16ac1b938794428b4a8e4e1b8add4714f6ceffe21670bd55cf0689a118d80a4793aa37948facd05b3e7292b64c1c88b41edba8ec499792b66835c67a4e708010e3e788091eefad71523be7c184926dd93f0d50798ce51fe04853a73db94ba4ec2cea4dbe4f6b870bf9b}
\pessHexLine{22f91e67f4f5791746b8a5011ac34bd0c2468fc0d96ffef8fb7163698871c5f406088792e79d46e00c53c9735ee94db954dfa8810028815b17f72fa9ee1ec98caa2b4a313798724127116905171274a4e36b24169a081e54a0d49680c91cbf7847afa10aa367c4e6107d01c437cbafe87cc7606fcf44c8af583e0311be426e21b0af8fe3e1d6c3d0f4c02b6c88dc62a1e16d5dbc58f2355317a765acc469490e}
\pessHexLine{75596eb75ea78fedf6b642044f5a6071e2faca2a5cd9d5592b7750bc5247afe4edb26eb1465ff566c976598e1f61556f14d4bde6822bc68f26abd30e8d297b75be1d7b88a6fa4a409f73c5c0a6174216fa56180e3db086ca8c29eb1d677bd9b0c9d8ce2067a62e447bd4eed0582356341d7b4c4c83b04719727f96b9c5cd9e39e5c8cd6d6ff674bd15a5742723ebee35210bedbda62651f75b483bae31062784}
\pessHexLine{4d992694bdeb301404349d3ad34e2003eb11f05099ab8ada7cb48d40811ddcfa6bcadf2a82d74c92f26259191b023ba572b50cee1a0d92dfc36aac16fbb5be5a3e5a8df50f5f3d50da23de75153e0aa6c616c7f67077dc6c465af5f68e5f43c5f6809dcb5cd8a6dbc82916a765e26f4076b61fdb9d04f8d7869089b7f97ef3e93b7798e0e2deed226b2d2d3bc35cd8230cef3c63272e06626fbb70706ed5bd5f}
\pessHexLine{d084b2b3b00ae853040e34bdb21e2dc18f865a4e18c86815b69ce6a62d7859af6741dd10e5142ab02a2c37306eb7fda675d79a6325b573eb694400a9fed71bce7b2c80eead958c03e5ad9c7d75f34e9b4a5682d586fabb59c8de2271c6b753d48172bdebedb6946fc28e2de8bfc7a033cc84d770df6db80984dc21e2583f71dd5ca38376b0db81357cc19278767b6bbc26ee5e8e5a96d49035bb81fa9b6331d9}
\pessHexLine{6be95ea8b658cd02b2eb1edaa42f31237a905dea3c610a8c0e7e25f0059f084ef1c3efa81413a27feb97c3606f21ed96d04edcc1b67e6ad70cee23e192fc5c6ad36cee23995ac0ed0a7823e9fba4827c847d3a4a7f86e71f1ea25a7618682edce2b5c53477c124814ef8e6e39fc9ba6a77129ccedcd946d2da3f8bf03690b6a88abdb2b8dd9c7061abfd590b74fb8390232249f0c6e4fe16b804d7e82ac5aab5}
\pessHexLine{bd9301a95fc2e08c2d1654024a7822650af6e699691b3ddd4591f9eb1ff8b5e6cf64fe0d504b0304140000000800000021004ee978fbdf0400005d1600003f000000757073747265616d2f5175616e74756d416c672f436f72652f426173652f556e6974617279436972637569742f42696e6172792f5072656669782e6c65616ee558cd6e1b3710beef534cd14325345aa73ef420c04565452e0a38a913bbe8}
\pessHexLine{2108048a1c492c76c9357f6cab86af7d803e629fa44372b5deb5e21f296d61c086614be470febe6f6677b837c8c6ba5a19b9583ae8f13eecbfdeff1ede7b81c7c8aa1c46450171d382418be602459e7dc0029945015e093430aa185f22ece7afa1901c95456016045a6ee48ca4a40247fb7359201cff3c9ebc3b9de4d9c8bba53676d8d88233646536d8cbb2520b5f6096557e46fa409695368ee49872be1c15}
\pessHexLine{8b7cac0de687e441feab928e99d5581aeea5cb0fa5a26f3b1c3c59aeace4acc8ea338cc2dec2e096a776b57652308e252a97bf65dc68fbe8f963b6d2dee5f55e3e29090e21d5e2a9074fe54231e70d81b137f82afb1ade31272f10f00ab977522bd0095b4d1ca15414c099d22ac40695c1b9bccab233da4e9f01d7f6894b8e4965bb67ab3a2d2005c5289d440b4c09109262b664cde6511b13825865fd3ce894}
\pessHexLine{245318646215ac583af88ab49751bb574e7ba2a67815f52c0c456a4169f2df1996a9148caed0b0148ca15fc689a68c73b4642ed051b1122d511cdba9ea2243425a715d56deb1191db7c883c290b50144d400a9465aa1a6845c4a43b61cf9c3b82b5620c9bdcd7454dacaa02e0772e7c78f78450bf869cd72817398451a9e44a50dc8d04b567e93c22deb74a5cfc380631f8619d04f1d548d78eb74bdd170203f}
\pessHexLine{f7b3e0604b6b3f6ff0bee566113545dd70bf968e73dfb6ddeb3fa0152e97486c842627303c8896aec1e9231fbec29154a4c0ba91106db5b54352fdfe4d909aadea85b0e48c8602e72eb53ab08478b3cbaa8a90094a8935cd6a440cb8560b333294ac39d996d40daf28b924fb507870f04312cd2f58d18fc6e0861407324cf13c3817b44d839c99178944935871180bc62bbe646a41355033f8521b419909fdb5}
\pessHexLine{4a5d3a00184403270b74a162a57561357912a9d4229056872d0ac1f582392abe21fc44ffdf6a81c50d5ca7d208abbfc44febf576a4915937314bbd4dc6a5f599a65a1d42b7822059ac6d3c469ea75170cdf02fb1b4234d232b63bba3783f5b9cf7d4661f427aeac691c0a8d6cad7e092f7788166b5869fbed066ec94c80b66500cce7dd82f7de16445184bb76a235e605932a2513b2dd32e05a651e958db44f9}
\pessHexLine{2f24c4332243ef0ed5db8e0567fa7913391cc495d6c2ba6f3465b90151fbc1d6141f9527752dd1c58b9e401c7742e52c9c7c99b0c4d03bb8a495c781b9ad9d0e343524022ba496acf88a3a6510b5ebe7edb6e0bcc1aa7ed6bc387062e81d70d2ca36e0887822cd15a9c9454503e1eb773446d02c5474726b7858e1294962f2afe274dfc30e7a8dcf43f880567b43f51e6d438f7088c07451ebc3df7ffef5dc81}
\pessHexLine{de482234711ed4ded404784072db7a1548054a0d985e7ce8e54acfd3ebb4a539949385c4919dcaf57d7850fe0f5c986beeedd389f0cc2bfd366b9002bb83fce744b685bc900a99917fa068776753e78f06005d6c8bf8fab03d32ba9cbcdc6e7d4f1eba28de27b4816318c9d7c37898a484a74361ca6ec1661d5661577727fe748f40088709665b34c3ee54bcd0c7ed666fed3543e377fdc73b7147ba0369c4f4}
\pessHexLine{4dbcbcabe2bb515d709a736f0ca189b6be6001e65cb8f91350e31a47d958cf9dd1745b60cb70b935d65efdc7b347b8d8a185536768207bbe60dfa603a2c7f50bd6dde506c44bf8d8d5f9295bdf57dc9e99ee3e9c46735946a51dff3c702bf60f504b03041400000008000000210055c459ad17070000921a000046000000757073747265616d2f5175616e74756d416c672f436f72652f426173652f556e6974}
\pessHexLine{617279436972637569742f42696e6172792f5072656669782f4d61747269782e6c65616ec558cd6edb4610bef329a6e8456a6526f1a107a36ee1184e1bc049dc38490f814bacc895b405b9cb2c9792052397b60872eca1c702b9b62fd0defb26d59374f68fe44a966cc56e12048948eeceef37dfecec9d9de8509473c9c61305bdb40fbb7777bf80efea8c1e5352c67090e7603e56206945e5946671f494e694}
\pessHexLine{5434839a6754c24149d20985ddf82ee42ca5bca2402ac868954a36c4558c83c2ef239653387e7878f4f8f4288e0e6a3511b2da6b74c1334a8a68e74e141522ab731a45653d4479c08a524885eb08577571908fe34321697c1f2d889f73a6889c1f3299d64cc5f719c7a7f844d2113bbfcefe6768ad90f121958a8d18cd22b798a0dbdb2b7cafcddbee3a99cc2b9692fcca7dc7642e6a159fb23127aa96f4ba1b}
\pessHexLine{dcb7f8a8c0e4658c8fe32725954409b9ad8453c449aa98e0576ebc661e9e2b96c70f183f1133173ddccdaaf8a02c29cfa2e8cece27d1a7f04c83adc69d0551929d83180146804d2994264f40cf695a1bbb22bd56484431e2d42d9ae133825d11c62b60087c810580ca72181a95205c3806a08cd9b875c6d424d2206719e58a295c64419f8aa2cca9a2a893550a8309553d421b6283744e0a5a61f5d0c0c920df}
\pessHexLine{b848702da55664880554b98846a564538282333a8292300917d6bbef59a6264e8bfdbd078f897a1d01fee9e574a4f005c6107abbf00374f6f4fbd0b33cd0f9de9183dff7f6514acfd9da002b7e550f314e0f910cce8f5ed56c0abdae299f8742e26a5e147a85c8dc626dd3c0b24cbfdf3a96d3a220e8afc610cd920fe6a315d2b3c9b695dd9402acd18f5e953953068de89b36d558e19c8aefc1be117bade875}
\pessHexLine{edb5d1b21eedc3708e524635a7e70a591537e02329cb7cae9d89f12d3ed37392aa468dabc8b696a9ff95b416274d90a724afa90dc076feaf3a6d0decc74a125e5991a9e0637920c7c65a5405bd6e110fd9f888678c701385440324d1f27ce0f46f97ecfd20462ea5cdb7c0aed62267d02ac2ccf204c35461f586d85d81182a33621c7e02551639da37ccec419605c1b2bb166fdfc2d6c8f22cfaef5fbf372068}
\pessHexLine{b25e511517b4480cd1c44529f123e34a0a2874aaf5a3186a2e83c5bb3f4a51312d6900c9002a249fc5bb3fb5c88e9c02bb7e51b69b270429d1c0a2d22b5752a8a5e0b27442f81809d629309f822c210d9810982f4439915ec150e05102631aecff32d8af93eebfb2ea58c34214744c96d3e9f298d8185e954e0b4c2fd8b3c206fab21b3c585a8b6f9c5a8f9fc5db9f610dc4069bc1d506a88189a4536ca93e26}
\pessHexLine{e6c588716ae4902c3bc4de8b7c858ce2457c055f27fd4bde78c928e29fbf1dc05aa99e751e901c9b39cd1912fc25d80c7640b00461978851823fb70e62c7b455b93547427585dfef1a9f74ccc6ca304bb0098d722c896548d9265e6067dfb60b8d98acaeee45d8d38581ff876c49bb4d4bba0dd1d651eb8811be78f39b136f7ddc6fbc74d0c4874ac93ad5e7ca4e5e1c9f7886bb46bb0c0dc3761933fea32eab}
\pessHexLine{a915b4d42f1de360de6be4184f690f10f08d6ad088d8546a83e5a6b10e1066b54654a35760f5a1d2ab1a9f09daed76bed60635131fc8862e2c3a562c9f599a53cb4a7bc170b9a4b6e7088dd79585369feeb8718920f439248026db553d6c6cec0226e0153983975b1da93a9c615addc0997e2321674648dbcf1d18e92b74ddb5f2a5f6b70e9841a36d1e30ed38dba8f99a24e9202cdefc6af59d6dcc5bef2300}
\pessHexLine{bcdf0f417233a36e88f9d02e8d603d9eee80a55828739cfa74629b49534f8b369a6676f54326105d399da95277f4b9d30895c22e1503ce92eeb2c336ac3a182113c1ef77e83db15cffc80cc7c6d98b314ac1e31d7c83ff3f1219cd5fc3859024cdcddb27e6977f1f9cc94cbf83deba73d55064737c114eb460b539f9578c45e13094121c86f5e5c7890f5f9c9b42c28c503e65527013d3bd26874e4bfc902b2a}
\pessHexLine{4b1d6b0df4b6a586a1094a441bdf8fbbc1828e8e7e3bd1e985ebd7c5f692007af7da48f80b15edb6f17279ccb62d52b3901433ec50795d681e92a93db07586e762159b7c199288bf5aba9668049aeb0ad7e7f02fbe3ab633b8983dd5b8452e69ce42b7a3d5bab0acd8beb5baedefcbd423eb2cc5cdc534311435006394a931fb66f3fbb3765cd9f6d893b3916a7367f25eac66dccd14fa58e422db04d6cfc9ad}
\pessHexLine{e35dbf1153e65cbaa9d9744d48509b443f833b92a5c7333f62e97e678f3be161d69bd831c95bdbb5ad1bb48d78bf4ce06738358f20d11cc76d212c7ef9a90f14a705b8eb2be9bde536e6ee770db6caee7925a8a2627a04e1d8d45eea609cad21640d12462d2137577fe6525009646320124b56ea8b4049660e2bd194a69eacf11177af2c748c6d176e4bd906b82f689a58e0df066bdb987f7ce676d562169fea}
\pessHexLine{76866abf65f910cf212f6c503d4906b353d7fcb53b425a0d5bc4ffd81a629faef62811d8e75b42d7692bbeed2a976ee85dd56bbce2aee8be875e732980f472fd13823db86e22e01697839575787e6f1661c1995b7afc67c37df77f504b03041400000008000000210061a31ec4ea0500005b1e00003f000000757073747265616d2f5175616e74756d416c672f436f72652f426173652f556e69746172794369}
\pessHexLine{72637569742f42696e6172792f5375666669782e6c65616ee599cd6e1b371080effb1453f450098d36690e3db8700145558a00699bc4297a2802815a8e24a614b926b9b6d520d73e401fa38fd527e9f067d7bbfab1255b08823a0e2c9b3fc3f9f9381cd28f07d948972b23e60b07bda20f4f9f3cfd165e571c5f222b73184a09a1d382418be602799ebd4189cc22874a7134302c59b140789a3f01290a541681}
\pessHexLine{59e0680b23a6344a2870d43f1312e1e58bd1f8e7b3719e0d2bb7d0c69e346bc15b64cb6cf038cb969a5712b3acaca6240fc4b2d4c6d138a65cb51cca793ed206f367a441feab128e99d54898a2122e7f2614fdb6cfc4976ca52b97bfaea6c2656920235b0f58e5c059af162b2b0a266f9dd7a816fa7272369ba2146a7ee8ccf192bccf0f987826e68ab9cae0fe2b79f7658f075f645fc2b07015934012c40502}
\pessHexLine{5e615139a115d07f0605535a79f3c156b399b8ca3c44ba608e465ea0598126cac8af12cae427b81406618a0ba1383045028575640c940649c023cf14b57a1bfd8f99654b84422beb4c55848585723a9057e86529919692516df839eaa84b34cc0fb58f687d56109f7343d6da8cd19a1c4b24be55b1f23fba8505460a95f536f82e888eca80b0b4179cae681fd0fef0102b52c7d2c6c0b603bb48d020adbc6e95}
\pessHexLine{63535adb62d0dbfb73002fd47bffeb05ca15d88598b96bc70852ca0927d0d6eee918b9e6a81c481d8e3398066ccf82fbcf82c45e1cf19be06e0127de2bfdf801fffef54ff8bc5c20d100e0f4f3ca3b94e3159c9c427bded7b1990609f5fe2bdf3ba3a113fa0a1139fdde0bca19e71389333721100a94a12f1afa96740f06521c1b087ceca3bff18a158e7c104c5c83084a6d4588df56231bfebb86c6b95da349}
\pessHexLine{7ba80395d8bede3d10fef57aa9bfd925f9b9c7dfb605f6f346c7579282bfa448e5893a1337721247023703d252b3dfafd7ddb56caf1b85b61637a8d184b4f61d452cacf421059902f85ca89cd61a72ded628e9534779ba6a2ca18d6634f8f0c6b32246b7ee656549f1f332f1ca35ad0be693c4b9cf18248cf6eddc0ccd3c0cbb60b22b2130b015a328e0238df4c44cf0fc9a3f02cfcc64646c1c92110688584c}
\pessHexLine{5326a51f0e97dad03741c71179877a3d303a1e59dbb6523a5c3c6c5a3d6b85103ecc499e25a67ea4cf9f3447f9113ec4bce25b7f093fd5ed1b147e0ce66ed992b17daaf98a1aba1904e28a698ddb80d98fd37a37dc67a53ba219488c19bdb77d23efd8c72d1fd5dbecf6ed15c818d5ca0c920e336d96a0674d866974a4444559fe0fc4d2825b95c807c15828a4407f64cc8c5ea633231164905785980a29dcca}
\pessHexLine{8b0c449d5782f8a619606bafc53345b970146d32d6a87857d8e2f6de04ee5eb0f9e093f92959ae67e60499d38990c3a0da26f746a49a7522426bfbb23dd35b16237fb616600a976342d9548fb04e35e3eb815421e8a2a88ca1b200dba192b85c32aa01dae64dba7a4c48b072236d6312bc67b6f88c3245ef167ff7f3c672380d2dad86fa2429164ccdf1c03d7c83e0ac3e3692ac6bef8781b789be85914ec145}
\pessHexLine{e7071da9bca97cfd42e0c8d37723e4ad9ff9301109a67742195b8e00c90ed1db318983efc1497d4b58232511d2ba59e0951f6aebc4bf37243ff81bc9c3842498de89646c3902243b446f87240e3e0a24e17e995e53e2f1135618f02ade4f81595f2dc43ae4d094c264e5ebdcf151b1d955ac42afd1f904dea0d595a13418d6861e61114fe90e447dba6dfefdb973b7e14468ec3c4dda24686e1859135aa99996}
\pessHexLine{1cb687c65cc2effb2680777ba51f4e352bd2b9471b43285f88222ba87c468985bfff047187659fd71531fa09589ae9a2b2fb83f49927ae6baf41346c8d9c6d43369059f7fef17191422133e24fec3c8199140228b5967bd352cfb2cfe976347eb807d70e3f7409d835688d81dd3e3d060b8c730b4ab7436f1d967b47dcf74ef803ad4e36737faf798cfaa67ffb49d119bd56cf8411632a17f3e0ddb17f256b8f}
\pessHexLine{bfc31348b7e8992482368b9c77bea77e4b1b6d3cc21e7a83be3e703a75cc8e978ee35e9beffdc876b7778fdeae679c3bdd956331bae763c38ee78fbdc29808ddf853c821c1fb1f969f9f8081a3d69bfbf1b229a8ad582334224438846f37fc75eb3f504b0304140000000800000021001be21bc4c70700008920000046000000757073747265616d2f5175616e74756d416c672f436f72652f426173652f556e}
\pessHexLine{6974617279436972637569742f42696e6172792f5375666669782f4d61747269782e6c65616ee559498f1b4514bef7af78888b1d3c9d640e1c461834194d20d2642193c0211a5ae5eeb25da8bbaa535d6d8f89720114e5c8812352aef007e0ce3f617e09afb65edc1e2f994982441425bdbcaddefbded6beb9171c897c21d964aaa017f761ffd6fea7f07599d0134af2100ed314cccb02242da89cd1240c1ed3}
\pessHexLine{9492822650f2844a38cc493ca5b01fde8294c59417144801092d62c94648c538287c3f662985937b47c70f4e8fc3e0b05453218b834a173ca1240bf66e0641269232a54190972394072ccb85544847b82ab3c374121e0949c33b6841f8943345e4e288c9b8642abcc338de85a7e578ccceb7e17f82d60a191e51a9d898d12470c4048fbdbbc2b762de95ebd17451b098a41bf94ec842942a74ef420c1a19d194}
\pessHexLine{f1c9b69ca76cc2892a25dd55d57186614f5053f830a79228217795708a088b15137c23e396117caa581ade65fc91983bbf23372bc2c33ca73c09829b7b1f051fc3130dd3123933a2243b073106f4009b51284c84819ed3b83476059a56d254c44421c61dd95cc8049f2ac278010c934660f2a0ba1446462908e79001cc999a024b28574c2d0261732416599e524551112b147a1072495171681283938c16986c}
\pessHexLine{b475b2163c9048702da5546484f956383706b96433b414d3720c3961125e58c9dfb204edb0c7b3d707f080a89701e09f5e4ac70a1fa0e3a0b70fdf4183a7df879e2d1b8df70d39f8fe6088527aced60a4de1f37284aeb987b5e3fcf879c966d06b9af2495b48582cb24c5388c4116b9b06b628f5fbf5c1529a6504cfab814393e8bd9dd10ae9d9f8da4250e11f2ed18fa7ca53a60c04f16cda5463853b54781b}
\pessHexLine{8646ec56de6bcbd5de72260f61b44031e392d37385551839f096e479bad0a709f129ded37312ab4a8fcbc33a83a9bf8a6a93a3cacb339296d47a603707744f6d0dec874a125e5891b1e013792827c65a5405bd66ea8ed8e498278c70e38648232432a2bcebb47017ee612baa2ea8d5bb9661b549cea20ec6aca808fd5460feb6d1db01192a33621c825a6658ece8c3c5a4508749d262b76c17af5fc3cee0f2d5}
\pessHexLine{f39f3f7fab6050c5bda02acc6816995a1366b9c4978c2b2920d3c1d6b762a42b185cbcf93d1705d39206100da0c0fa73f1e60f2db22127c33921cb6be629c14268805168ca4e10b514248ba7844f28b453dfab338443eb02734d9413e9158c040e1fe8d49ae4b396ac03cfcd8a138d0891d109598ea40b6164193745d282d29be84bc29ada65193c4e0eaad35d39a81e3a17af7f824bd035d880ab616d8d4788}
\pessHexLine{a433eca2de29e6c198716a04912439c2768bd50acb8917f1397c11f5573cf19251c4df7f396c45c6605b6c1057861eabf838454035e96aed9efa2e49b1cfe3e4826d60057c5b1cd022416446621ce1e5cede6e1ca12bb7e458765d71e85407dbc233ecebbbf6a03193c5e64e841d5d18e4bfcf86b45f35a4eb106d0f6a0f62845fbcfad589375a87de150e9848572859c67a906c40c515125fdab668954d879a}
\pessHexLine{561932febdceaa9915b4d42a5da9411096585f7c2dbb8b70af548306f3da4c1b2cf78bcbf060a86d3638c502930fb56e6a7ada67d7dbf36a13d45cbc1f139a986818b13cad54f34aa7ada0b35c4ceb094283b54368c3e9068d1582f0c8a67477715694a3c2a569132ead5a21e7f06ca759aa512f4c871b38cbaf24e4cc08a9dbb843227d8e27771d7ca9f75d86ca5647ae6e30e8b8c8a8c52531d24eb878f58b}
\pessHexLine{d577b6366cbdf78fee7ebf0d912bd97435ab9a7877bb8ede45f7c01657c853dcf67458aba5526f89d6976651f5fb241014a3fbf7a25e395d640b85cd29045c206d832a5b0b6324f89d46398f6c6dbf6ff65f73c4171364c7490ebec4ffef8b84a62fe18590244ecdd387e6ca3feff6b7f680d41ca4462259e083f6fe0a569b93bf61096ab79998e0eaabbf8c3cf24e0b53933c1807ca674c0a6e3c795045ce69}
\pessHexLine{09ef714565ae3dacc15db7d0b66b5a29a28def874d67414347bfdedf6ed747f41f43f4798cf9adfe1e2af325c3fa658d64df1475e591628e3d292d335d7b646c07b4c6aa9c7511c9978188a82ba56b8246a0fe3011b8ce867ff1d189ddb8c5fcb18633d68fc6e0761d5aed119615dba756b7bd5ea51e2bcd927b9d2323539606608c3299659fac7f7e566f26bb8e39291babea7b971b947428a5fdf0d696773a}
\pessHexLine{45ea250064dd68bb95430f4d2e0e5518fc0a5dbba9e92544a019b9d7b5a3a6c1116a93e895d6f793a5db3327cf1d28b2f69ef98d4cb7493b24b507606f78c3507f86a6c54dc7afcf8055dc7003f7ec3144ba3e729b75173fffd8078abb03dcf2f9a849bc39c3a64186eb76457de3ad6c401505d30b09c776f84cbb63005999eae69c9d5d52d635e818b565dd144425ccb5fbde686ab7a9ed78876484074462ed}
\pessHexLine{90fa5b2217322329fb81266f57ea2dec6db65c47a97760fde0e5be69c7a97120da51f9ea1b1a5f5a832da7f3fd1aa6f6c6d5ee2eefb0ab846ed1691ccd770d6b51dd775690f43660da49f792aaaf0298f1db8f0c767a5d57911de0061d221ce07d0d5e9d2b3e05a04e0149e61efb331b229d2b8da40aaa69c87c9ac7eceaf0bb705b7e933cee87a3ad7308d1f13f49a3af583ac2b97f871c5acdf14113086da9}
\pessHexLine{87f7967d3e559a875eceac8d0cdbe519f2bff354ab71b926db90c825dc9187c29e4580cf8c3a03a7c4762ad3eadd2f5ace037e11e92690e095e077ba695c396f1c3add9c5425463b5f947069d5f769b62b78577ae33fb75ce80d737b2c76cc6f8a0d02f3132bfeb3e677cb7f01504b030414000000080000002100fb64a4e91e0e0000dd5a00003e000000757073747265616d2f5175616e74756d416c672f43}
\pessHexLine{6f72652f426173652f556e6974617279436972637569742f42696e6172792f57696474682e6c65616eed5cdd8edcb615bed753b0e8cda8bba3c406d28b0db6a8b375db009b3fdba92f8274c1d17066d8684499a476bd35021445d107e8456f03f4aa7d833e8f9fa4877f12f54fcd8ee34db14662cf68c8f3fb9dc3438ae407cbe88215b79c6e77122dd2183dfef0f12fd157e59a5c125c24e8499621fda3409c}
\pessHexLine{08c2afc93a899e918c6041d6a8ccd784a327054e77043d4e3e44194d492e08c202ad8948395d412b9a2309bf6f6846d0e5a7174f3f7ffe34899e9472c7b838ab78a11704efa3e50751b467eb32235154942ba087e8be605c423b9ccb72ff24db26178c93e4139020f93aa712f3db0bcad392cae4139ac3b7908e97f8969532f9aa5c5139a3fd73bacdb12c3919eef3b5a459f25b9a7fc96e22fb2b0623ce107f}
\pessHexLine{aa574796e883e5cfa29fa3a7af4a9c2d6fe85aeec0595bceca82e65bc43628c539cb698a33f44a298c52c35044d1c50ee75bd54a7908732a777b22412ff2ba007f0bca72b4615cff2af09e20475d629a0bd32995c0364a592e242f53a9bae07c8d8addadd02c6f282788ae492ea9a44424e805f45a6955d11e4b4e5fa3544941046279768b56b791a29b320e12142c5f2bf136144c4596140007cdb1901fa39c}
\pessHexLine{a12d96e4147422400aa4bc61fc3b0160047602e1f55a6155012a07c9cd73df4f0ddb4760a094ed8b52e215c05410ad48145d834df493378a974067e877f0ef676c4db2efd11bc6719ae9a75fe84feeb96025076e407f4b24fcfa3996df2b2f2dd133e317b01022ca5d282ff72b88a186932ad3696f09b020c44a298d999cb37c832708d4b4885c938d369086f64bedae8576dd19b2629d5bc1e208c19fc58aad}
\pessHexLine{6fe1c7a63d9051d72aa81b42536bbe0a798915d0108e934a852f33b0f61e5c9e641aac313ad334c6980c93b7e20e934767e7405e6bf9f69fff454a23636e05351b0a90882ce8ae29b94192e35ca8381390c50cfe54a692640bde58610108caf08a6402f0a8ed6d90af9d46e5ad6ff18cecf7b865f32bc3eb3383effbe08005c9af2967b97a68bda1fe5806c9a7a03a2f54602b40397f2db470490b4f4a9b3869}
\pessHexLine{68e8118fd1b9a56e35faa2201c4bc6134e4cfc2e209a2f58bee530e2a87f9ef02d3c2b736be3f35fa1c7e88fe64b6c98c595bc46a061de67e72a810018ca9590d6cef0151705a496e7e54ade162421afd533bec90c4a0612a70711a97124ca4caa48b53862562f950255b2d0d90b67cc06a8288127055439cca8ae9a8998859e2b23fb3dc090612500224a90cf19df835e7f26eb3f40b604332cbe6a106a43ee}
\pessHexLine{5d402df16da3425f0b5723b07a3e011b4bc7aad60fa10a2e2f1c2e10461cdf5469c558c100c0e577eb7633ec7acefff53730c23241be4583691bac3ae174e789dfd30cc61039e486a10696562b796aa25d45ebd1c9aaebe5c87e9de769fba9c90ca3fa9aec7186a0ba420b95223c15ab670dad66271aa4794420b18032ac92b72f48b5c457d7609183a5360dfa0ca129ea9e71a2589c9b2ffaf3183e83e516b7}
\pessHexLine{fbfd5cc1edaf4ef041b907354a3457a396536932dc06b233546bfb52a537551dd9148c54edc9812f570855b16982f290843b1d7eef21e74e44fa8f9570817f3d2077b396b65a2b130fb45a042566dddcd09b42cb337cb3b499d840a61ac51181e029b577b0d42334cdaf0987d96ad544d5882aad4526d826400352058dcda1ce9b176f4d43db58aac63dfd2c2c0eef984e941504c936f386a4018580a995fdbc}
\pessHexLine{1e8c2bdfbe6c39748f0b61c7603b7753f8860cf91dccba24439d696406534bcfd79d314d8f66216e570cee96f5fb9d594755bbba4a34cb67ca1e4d63ba2c5a754553c6772009e0e1ab1432564dd51a47411bccec278c9f918d34cb568743d1a4274de9c4d09a4c66b6f1c0af569e2344dbbe9caa3904801a73f8f9eddffe1adf392a8d292ccdb77ff957a7caae7f19cd5153b91b4a3541d252d26ba2827a208f}
\pessHexLine{0b1dec504d8604aaee85deece97a9d11b712a34db4a15c48df80a68db2168162710d3fd95e0756dd43c634d47b864d23d1e4b869244f8c66865adc6b6023fe88bd5fb60dbba60246e0159455903ba1d0daee6c7a952417ca133b92a315834e1bacb48e4c8d0f3557731055c9a020b95af3cb6e83dca4e96b95dfa8287a6e9ca23ebe308b683a7aec63fdf9456371ad0afbe7262c3c22e71e19eb4243ccb4f409}
\pessHexLine{9ffba4fd5c32e4ed9a4dec931e6cef311b81c8423b514796f65c2d7fe3b127ab7dae86cf86ee272df53c839e7475d50a34044face3eb845a23b3b7610fac2bafa80ff158dd58bbc5b26ae2b961863e137467e86eb154cb6f4534d0452bb2615cbda91064bf821a8e8a7a951b8bba4ea816c74d4340b7494be1b0be52dc27b16d821126ac38331f0f42b6eeefb56c3adb103ef7b8bc33901beac318af049d40de}
\pessHexLine{24a0a6c7e63a9c06030a21f21a6081dae66b86d190f9c2e26604ccc3c035967e6fc8d5ec6be81a030ca5e201ecce49b66dfb1b6a8d5475107c2d1a8f97a243e1ab250b4875f3f0dbcdfc43006e18b032fc31003c947a6f1834e0503c981777bad91220c8528a556dd0c0b240857dadac560f699e135beed5289e815679c37cc432a863b83180a67c59d9c31469b6fcd12a8c665fddfbb95f6fbb4ce07576d5a1}
\pessHexLine{fedd36f62438b1642e3da778b4e23e581bea61b47c49fa68e9ee83a0af89c7b1a7f3e5585c3545889bfa07d4c85323446dc9098c6ae1bde96f7fab5a214fc4d1b8abcd7f5c01bc96bd65500db786a4fd7367ddab11803b4ec8dd42306acdb8e684a0e23e10847ade623e9aa9c9fb0c464f18f8e6cb73d2c2e7bcc01ca3eb0b7894207573d8fef6b528ae7d350deeefe0497befc3592bd78ca4de7656e55624fd}
\pessHexLine{68413f4fcc46c359b92120393402b8e06cfdf45549afd50bac9274cabbfe2988bf9ee99555754955fdda330758543c01884adc9a025ae47aa1b7ee64f89dbaeac8bc0373b35cf54c3f39414d5ee8179aa87b4be6bf14704bbcc6de66c9c2a544b5de84372af43ab5b3d9a42399c499c98a1febc7d50e1df3169471b50f8e7a5b4966a44c2d057ab347392afa2c3e10ab81319d8755bdc5f87204627bb2c5d01b}
\pessHexLine{3c770234e1af422d99a91c97ab2ff1542139525eba85b790f505534f8f457aab58352f685e52b9bb2c12b6b92cae68fe27b5bbeb5a45dba6ccc96b695ffa02b24079b511a98dd4bd43a8d53581e1d512b1cbefea25a496fbed0fff86ff94987a71fc14229166fae3db1ffe73aa2009ff8eb0ca1dab169b8a4c9b9551db32d3caf770db6127a919b47ad39f7d05ef79dbf32f78dbf37dec27be096b35b35f6d99}
\pessHexLine{56b21b3184037947493f95772958711d953091635f44e4f18d1b8c2b7c398441e6b3db8a2005d37d61f6327e33b065e0b49d80e101bb516f36be8d4c8acbb70a24376d0ad53b47d5cee49ae8084137fe82e727060925d895b55e8579652fcf2f7d863186bd525c556bed03bb6973c571fa9d5ee28038d2d99e783b5c5d21edf6691684ef4b3d84e0fcd60e3c9119295206bde181247356611cff8f4c4dbd036d}
\pessHexLine{7beae872b3a1afbb03b76a3d98f72b526125e5a33b5492eeadca0465a3c670b1596b193664b9979db5d100c08fe0af868ceea14fde4b2d9dceadcabed337ae06c4de189c182cb5cb460a4a17bd5383aeb5b9116c6a8da965b0b6c93a3683af8fb4e17ce09d7b217c07a34d996dcc7001d5768069dd9b353f57593b1eb7b6a823d0e05f27b8406b4dd6218af86175c823976b27a5f084b0b66ad62a56146dddc3}
\pessHexLine{6469a0ae3650438c40291aa3c6a12619623c5ca4193059b6a6fb5095568d86732ab5bb24aa46cc1e9026bd989dc0b66d3503e16dc97aca848381db9e6c7b006dfdd4535a4e23b24303356b969edf479499a0ec8db05d90c5f1789d3ceef25ecf0d88b3184180d7dba7dfccd65ebe0af1eb980f1bb57b1c078266c4ce23f6fd7166033a3dd495ee3dc80f4135c1437ef87fca0f032eeff8eff00cd1cf61284f4c}
\pessHexLine{4c193bb4ac33ba465a1c92704693ce29f22cde4941be03defb6ac269b3ec38ed9f56b9b6cd1c749c9935867a3983fe9d97556acabdb43b1fec86409a579b7bf394134922b1c30541a53a930c494f900273d579a9cf9eba8d12a73d13f4f6ac5cccdd1c7125d955c5ef617ede3b3f9f9eaa85bd3c097e7512341b7e980e3f4c871fa6c3f77d3a4c1f4add8752f7a1d47d28758f57ea1ee59d5063a72e46797594}
\pessHexLine{ca6d34302732ecc9e8d6ed11f551c468ea28220a3a8a78a5b9cd3a8d18707c7fea4062e7d87def21c4036e7b083e9fa83cf1a461b4c641c0a531a19a5fd84dd27aaa614ceef58ae69cff3bc2e1bffa5a8299c7fceadcd5d7b11e7d46cff01d78283ee0ec6defdd195e68684454d7fcf45caba277d744e64a21774b913bdb3d677b8d8984da46f7fff68c3bd34f38d95221097f0757bdb4add9b87125f4f28d51}
\pessHexLine{226107043d80f95750a995037b0f1562695a724ef2545de2f4aa541f26c142ae410648e829b94757258db8c393f75c5f76e43f39d0862a6f66047c90dbfd70305336176b71628d51309685d9f28209f91332a516d7b7a47e30792fc5b5b28e3be898ea7338c6a2006e7d52b2da40686faf50d74bf18dbd9facba962ac0a4a658583f55b2fd8614f7e34a2fc36a5d729d4680dd330b9444cb8916404ad36e328e}
\pessHexLine{d1dbbfff432d7f0579a7ab79c5d0a519ebb691968121515d6063dde5c69f9b1d83cacc7a28c59c53b3d9d3de91a736d49bc3b2e6debaea520175d5d47a69aefeb139bae79eb60bd7fe9817b6d962cede14588be4bc2a99f57be8c56c7dc4dcb56c15b1c16bd8fc2b5caafe4b7b771b0fab1afac3a4c77ac71ffbc3ad1954624fd3991acb8347f23e70ddaf21bd358feab904b1aee11bd744aa2495c2748d6e68}
\pessHexLine{5dc01b88a9b1ab39b6f95749ba4bfe468afd3e541db1ea1fafdd2740a2cda127c0cddb9482e6051391dca21d0d1e45e85cfc11cfbac6692c07740a3b3d228f141f7dce3a6215323b958644df5dca8e03ece876acdada4e331333ad79a4faf8dd99f3d08278ae41bd8a6fadea8c39767c0785dcdcc1e99805db9847de79e5064e50ff8fdce9fb3f504b030414000000080000002100e0583aa184050000b91100}
\pessHexLine{003e000000757073747265616d2f5175616e74756d416c672f436f72652f426173652f556e6974617279436972637569742f436f6e737472756374696f6e2e6c65616eb557cd72db3610bef329b6d38b3463d3191f7a50269d7155b79319374ee3f401207025232601060065b31a5ffb007d815cdbd7f2937417202952546cd96d7d902512d89f6fbffdb038394ee6a6acad5a5d7b98c8299cbe3afd0e7ead32}
\pessHexLine{bc4051a67096e7105e3ab0e8d0ae314b930f98a3709841a533b470560a798d709abe825c49d40e4138c8d049ab16b44a69f0f47ea972848bb7f3f37757e7697256f96b63ddacf3051f5114c9f149921426ab724c92b25a903d504569aca77542fbaa38cb57e9dc584c7fa008d2dfb4f2c2d6736565a57c7a859f2bd41293668fa0e89fb52f3939fe26f916e6463b6f2be9955e818c8b1ce721c051eed25356e5}
\pessHexLine{75ed9414399812adf0ca68c8855e55624566ceda5d208df642690746e735b019217d45db64e783767a8b98c25b7aebeb92a1ba4317405b098f0c08e647b0b2940979365648825248898ecce90c961525da05948bda543e85f335da7aebc758b8412c5d42c0538994cea8588ede5fa345ed5f43292c018639e01dca2ac425b24cf1177a5e13013e578a580099729f8cd23ee95cba6ae16ae7b170295c063ca8b6}
\pessHexLine{21345a6f2a2b114a6b3e61c8965e58046d3cc550569eb2c53c7369a8bd16053ae213f6eac65539864b8d108038b69813de6b1c42c8d106e0b2311264b921535c5f91ff210560c2483b98c1cff4ff17f6338549449a9f5e866ff17902f4b791a6d29edebc13fe1e26d113ccdab02fe2efb0680ab70c316d2bad5a9379286e6036a3df9cd7c76bfc2a258ec02cb8e9c482ea7daba87064d3556599d7cc4c875c32}
\pessHexLine{b2e7b020af4a12cb2c5971de859c815e446253604dbe2dd521e6db6618e3efe33fc42749d6c2aa10c76684d43d6cf62275dfdb34806bf3185cf7b1dee7818418bae077b4e618d7c45250197d2a5f73bdf9953445992363c0b028aafeb8e8192eb7fb9e51e861d4a1ec4f147ab64bab7d28c3ec0dd97af8f257aada681fbefc3dccda746c37b79a92d291f1545e2a1f75b5e06465909ddd4ccd92e4744991f267}
\pessHexLine{175078b62f1a0a3a647658e021ec60993f46618b36506f6e30f4242b9e44ebd552f53bb3cc896305956437fa66ffa49760bf56e959ef798cf14569b420a5bca08fe674b70e247ca2017d2df20a3b195ed48180dd81d0c872863217766f65a2959dd47a841b24f7afaad4a5d79e15a304a30e781564874e4b17743e9e10312f5282ee440b52dea8d456f45bc51f66499ac3e45bfa38381cd6132f6021fb613769}
\pessHexLine{2772c15ff7b3474e8f1cbedeabb354c6bea6607368b2aa303f2918525e9a1b76b2c482479b8d2b78c6a082afb013b7e6c0db9588b034aac8c6f386b18a043b749a74ddb1bb223d67b75910ffe8255a8a67d26461b2fa29bce3be27a5aa8db095aa98ef363076b50fea46b46fcd00e5303c75f305c1bc9584769880bdc3c410f4cec2860b3f0fe21c8a1ebf8ed43a2cbbd8afd89d05aa58b0f195755bfbadcdc7}
\pessHexLine{ceae86f94f71be0bab29dc419dd28bb2d9c676de1fc0951e0cf9c8ed2106fa000d2c74d59bc18fedd7415469d447eeb4a1b7ed8be7f57ec3c78e0a8f49c030949d003ae675ecfd80250a4fe32fe9441ed57d8f621cd14ccb233de3d2096547de5b636fc200351a403c86596d62c98b57b12b0257a78735ee8b85b2f5dc77fc78fbf2204df6093fe53c1d26e35ee6c4f96538f7e812b8e71008a62fd8c0c451a8}
\pessHexLine{871e04915764b96478e2fe43f63d1398e0205d9a3ccbc38915421c4f9e31723efd902eb97c6942be61f0eed71104b1088a467c696fbcae194cb7908db810cdbcb774d3959e874a3632832b6f8955d36dfacc8e16909740481b7ea26a45730f7ffcf9df33ac9d648719c584a2db10f9b62527cb4a4700e0cdf74d94e1e7b45b33ed75a4247a111f23b665980d0b21ad012365656d30d9dcb1b921c3b8d95e099a}
\pessHexLine{e6c5bb5268b7a70cc1d09c0ff009df7bfa05f85f1b72eb37b81df7228f2bbbf72f7ed6bb13ff03504b03041400000008000000210082f7f33ba4040000750d000036000000757073747265616d2f5175616e74756d416c672f436f72652f426173652f556e6974617279436972637569742f4c6561662e6c65616ead564b6e233710ddf7292ac84602227ae045160a348862188101c7ce4c26abc1c0a0d82589}
\pessHexLine{4837d926d9b61b8eb739408e9893a48aec9628c963cb41b410247e8a55efbdfa9c4c8a33db744eafd601466a0ca7ef4ebf870f6d8997281b01f3aa82b8e9c1a1477787a5283e6285d26309ad29d1c1bc916a8d702ade41a5151a8f203d94e895d30b3aa50d04da5fea0ae1f2e2ecfceab77351ccdbb0b6ce4f376fc12794753139298ada966d8545d1b40bb207ba6eac0b744e9ad0d6f36a25ceac43f1137920}
\pessHexLine{7e9601c5af955458a309c7dcb87652556fbc3357cab62668b312e7777ca73f2c099c63dc7aedf8814fc5c9e49be25bb89241df21acc89a076918c9121ba42f13aa0e568e6c11beb72d3a8dbe28e640bc2c415913a4361eac412030b19ad87b1389f0411a45f4344da5692158d0c4ac54a1951534ebce6b453fee35712d8a4f6b7408da83b1f9cb601b743258f71d20a301955c6005d6b1426cebc8febd0e06bd}
\pessHexLine{17c040d02b7f90280a0ec0c648078fc9ea5a2e74008f8d747cb44455f12f6d4def73e81af43f80414d1a72a0a4810516caa1e4d0171d3d1adf2772082252a46f1b469b36939f644a44591959a327a9624602233d010a94b0224429aa9ab4d01a1da4ebb606d85390e466858a2de303aa96372876b36ae50a05d01383944cd9aac8dcefc9d025b3324a344e2326bf302b6318253c78356920ad17409fc7a839da}
\pessHexLine{21153cc1a8929d6df96feffc65fa1f0f8de19ea9a26b1ccd3c0a0696ced631ef365e9b24a7a8088a37525f6a129c67b895758ecef5e47338007f2653a3a81715a1c80310f36c3d8597dc1c6f5c61a63bc28bcfe95cb4c41c3bb7a3ab248e4c031b37faad3d4732cc765c19501d9cc9a8cf18298a3be9b45c90ddc7036e9ee0f1596e9eb24b3b043dbe44d0d356679e844a977b2e52022df5c316913e1987141d}
\pessHexLine{723642f1e36742d27afc3248adc4656f6314537fba23b914d53e1a2cae5126ed299c55d2c7ccbf6e6290309d81c0ba095d7f5a6d0e6c3039db5ddabf07d378f3635f1152dd8491b84de0ecb99679b3ff14599a91a95a06b54ee58d8acb3a8a424471e69298bd3f5c14ca5a576a021cd3ad5e4bfbf70e97f39b91bf1e5bcaa89aa2d08abcb5759e6924b381592a8749fb2f1368ac211b4d1ba2a498cea1bac208}
\pessHexLine{cd9d76d6704720c07bacc405a58f6b1c86e8e300f46bb4c33f7ffd9d1fbc1e5e49dbc2e14a7b32fc75607360061f5f02f4b9f39085b44d895ef1843515b172db8696d686c669ae0ccb88efdba065307d4741d517e5c31199c110c125a1c0097d240e4ab55435d9856668dea24754734dd3811bf3b1281d672de246f94400c47c602970b79750b6c9184e960ef11920f32e55615dcb68e16683d28da1d1ab39be}
\pessHexLine{96f4e2e3e36263445c4523540b161d6d2b9a70fc5ee63e872b3e900efe031ec9e7bc4bfcbf868baca7a652ab79b8a55ca9b5d996ed98fb71d2e1e1975beb20fa5e9d9ea6c02f70083e1bbee96bf89bfb6c4fc028b5e94dc79a0d448df3b8c7223d338b77a097779a4bb25af735a862705c8ec12dab04cb87988672331ef378662c81ad6e5b1a23d24036747c3a46332189d1d5af40929c7f1e94237bfe00cc30}
\pessHexLine{38f40d7e96e07b1996e1ce50715f872696a32d3434cfec0e1abc900d9dff02504b0304140000000800000021008124c5d4770a0000c73e00003a000000757073747265616d2f5175616e74756d416c672f436f72652f426173652f556e6974617279436972637569742f506879736963616c2e6c65616ee55b4b8f1bb911bef7af6090433480a6bdf021076d26c8ecd8c81a985d3b6b2739188301d54d697ad3}
\pessHexLine{2f93ec190b1b5f7d0ef207f69ae467f997a4587cb6fa2569a538181b862d7593c57a7ec52a524fcea3abaadef06c7d27c92c39234fbf7afa5bf2a72665d78cd631b9cc73822f05e14c307ecfd238fa81e58c0a9692a64c192797354dee18791a7f45f22c61a560840a923291f06c09a3b2924878bfca7246ae5f5c3dfffef5f338ba6ce45dc5c5c2ad45de305a44e74fa2a8a8d226675154374ba047b2a2aeb8}
\pessHexLine{8471b4944d7199afe3ab8ab3f81be020fe739949ca3757194f9a4c46662805a68f3f1c5e9442f226915955ee3bf7357bd7b03261bb08754d37552363f32e066dd325cbb3723db9e8d1663e2fc070294c8c5fd68c5359f1490a7fa492c5af729ab082957217397186d113f09a8133bd9f5ce625a7491e2e143d39ff55f46b02b2560995c0323a5b521575ce2423f5dd466409cde14960bde8b204b7fc91c1b77b}
\pessHexLine{3fe69ca62978b92005b823d7049920ec9ef10da1896c80cc43c6d99cace105a992a4e11cad4acb94808161987f68fd5ed082b5562792331693eb6a8d8cd595c8d463318fd20c4412ea33511497546482dcd3bc012e84a41b88a1f71080e459267eacb25212d12cc5464856a8f02c28ac989a575f472545e1325898023b624ed87b108254c6a2f00084ad1a9e28f69a52c28394d50ccc502619d32c1434e15554}
\pessHexLine{2d55e853a939e3a0310706e40d8858b20792684fff8d20725333209d543c15a801abca94e4dacd30cc4bd08b00e86081a17b9e1acf741ea90c7e6ecd0ddad502285ec18fd64ca28504fc2befbcfac76d1d13e027652bc5a80a18f293289403e68a205990efa9fc00cff44a8b36630487c26bb3faf66ba4f12122f067565ba785514e1e2b819e7f06a3acc7e2c2e4d3c7ffa8ffcfc80289f879333d31b64cdb79}
\pessHexLine{4042d3ea79f370c738033ad6e7c8e28238ae62fb14062825deb2770483528d02075ef34b0ecb1af9fe0a23fad6f6e45a34ceb4ddde588b28f3e5ce1755740952b50206dc272b95894d00d0958464e3b4639c0ad845f3fde1ad00e8b821392b0a0a7968252d72dd8e581555fab92dab4938552c88c1442b0071865e6710ebdcba42a0ea8e1de250035ecda1b5fb4780a9971b20cf57791401160c87a18f5405e4}
\pessHexLine{df5529cbe3cbba06d4a71a635b71aa0c6b20d40093acfec64a0cdc0c6cdf056ce6f4282bd01f786e374e0bb52a68cc7100e6422c7351ab11a7633c1c648c473dd3302e108168f29ac464647627ce0cdc0dc761902d1617da198d5ec00e015fb11f18e37b1c4b48e07717e6912261851ea41178413f8b8e18212e29a958de85646bc207a2b4ec6db945c0bde87280de37e05adef7f47e60dcfb94456cc612a127}
\pessHexLine{ea946d3324fa6242cbb29264cdc15b08c5cc469344258a55c58b610f0cf878043ea815336c6c7cffa5f8e0a08b792f34880d75cc6a18f7a0685ae1be048d7f47cbb56246815fca12c826b03fd230acac679db2eb716bdc94b631af4216c5a81f6ad38efa22788be27111ca43f47a7605e38826010d39e30881618744f729a84ceebcaae0c9df498cdbed30442e7e6f1e8681d325a967eb953bf3cde3090ae801}
\pessHexLine{2df376acee6abbe89ef28c2e81e81e46daf2175d6ca0fc981a4b48f8054b33dcebdaddbededd56e5de1bdb118bb531ebd3c77f4ef90a0c412fd8d242afbfb8c153c307bd034d793b37f4e624ce52728b76840f93b3e06fac752aab0267e1b799fa3a3e4b007ee46c25751704a7aa4733f5ac6ffb8bc3c64922de04b0b9acd20d12d62fc6b67564a6068f93af29877dabca199e6df5d195ccfa99ff6a4b46e0c1}
\pessHexLine{d8c8d338404efd67d65a7290c2d808cb57285c261540aa92b2665297cd5e7f7d2f775018d6272c7dc5ab140a74a2474298d5587473899f03e58c8c9fe18431b5ac9ad21455c0f10c29ebfa689c47acc3af54f9a2e0c78bbcf57c48da0099f6d99a2034d93e85eb1b6007a029318381bf2e59421bc182822cd86c6938db2ee67a2a36591960b89dc22a9d7a84c58fc54e0004fec6cafb8c57a5a9d2ccebf88502}
\pessHexLine{58e05722e7aeb472f47b4a2bc72a09489e416de5270d0cb1c51558dcb4829c182ed9019c816155f9a5beb5402ba142d5c1eadbefbef663b6204a7d7cf1adfe02ff3bbf55da869c916fc85b23d3dc6b7d6ea6cdedbc1b33cb2ed20b5aea9f3d96182825e3be6a7d6e886ff37138ba1da897fd989ed0e2207ceda9c97eddec0664f811d6525ff658d24c9b9b79db6bf70194130a69d33eba37a4116a17ac8776aa}
\pessHexLine{361597b013268cc2a6b002a50288b806c250d315749034381d50c7740dda6003a854ca378000ec446813b674d0c80b729553810bbcacbfd335e385caf8b5dc98d1891be0f68957ed47dbf32c588d6095979404dc7496b2859ba3b4e3bccf0368da55bd3779667b03700abc3adee9e96db9e70901680f69a641648ca4878ea30046ff223d60b12f440c1a0131e2391e651820482a21557f26cfab07df41f63b94}
\pessHexLine{001ea4223884085740e78b000425e801783039cd358f1fc8db4f1fff41aad575062a0de096bdbbf5a446f81c5b668eccf560b8b398b3ce2495090e77217433d26bd4db5f4d4566c099ca590e41dc69db66c8239fb15ade7d112e89921ee093d3f3fe8f7214327bc41c85f43e5b8e1a93e6c01c65489e364799458e95a3fa8c8088f00c6fc0d498a2902e699da30b99a9cb356cc538ec87c3934f7312c6ded714}
\pessHexLine{7bd8e6c240072290e829b7b13b04afe7010a60372e787a60f85d1c1e6a7ef1e3849aa7f739426d529afd432d2479b2500b173930d426580e5bf3be07df69cfdbdb5e8775e77f41e3acef0cc8dc92c17d00c47725181e00a9634617b986b4b93e047b89269778a90621c05cac6a75f52dd5c596cc43adb0f143c4511a13c7379f7efe9761261e048d4f3fff3b8a6a9edd2bdd682433436e0b2a79f6fe164f3d54}
\pessHexLine{a5bfa764e3a752bb7600c9cc2e6b59b7279d01ea293e3bfd3f3badef35aa67cb5be36ed7d3df57db5263482d7289c078439f161f9df2869cc48ae96f8e849a5291f86afb6ccc905257235d8fc94429f68d74e8f90a32373d707d15a9958a7b2da0ce14377f61c9916d00382a55f2fe36cb978c4b58405dd9711169af07b56d65f43fd5f0deb25a602f274ccb249a97c06e23c30c0b762bd09450aba7c44e3005}
\pessHexLine{63dbbc37f60e52585b61ea35f7fa422455107aaf95e18f1a44fbce47c623b7b3d266dedd8c109dfa76aa2e821ea949fd21558b99d808ef6efe5db732c0377849d5e42c9f0d50ae3357b4fd728a9ebb5d3ceeec3067ebcf4a4177c082ce219eb0d305c0d357e2c35eb167b3d812dab957dc9300c7ba389d0c38427d2223062c1e377cbf08a38dc44137f98e1a6924beb0f9faf8c36be7d66bcb503b745e8782ab}
\pessHexLine{d5d43e596ce97eee630cad531a6c38008e1757ba85fcf8036bf70672cb50bbf48f8742abdd9d3f596c69161f65709dd668237170a4f8827250fdaee9f9ff24d0d286db0be23f981f6ec5b83299c5eff446ba4df70caf71069d9d51737464216ec1ae1146066f6dbc7bc66eedc17bcc337ea6660806e767ea23f0a07f8faa0fdd90eab9e34a59748d15c274d9d7cff2176e4efde3c15d5cbf1b5b96d870db4fb5}
\pessHexLine{8255ebf494f1836de605790d155fb9de41879e2bdda1be20be45d57e6375145ca1f243e6c475b1b7b348f700e766b2b5e7563e6e4238bd72da0ed463f2aedfa8f9ad36bfebe507bf4c533f1bfd2f504b030414000000080000002100b46fd6ce79090000352800003b000000757073747265616d2f5175616e74756d416c672f436f72652f426173652f556e6974617279436972637569742f506c6163656d65}
\pessHexLine{6e742e6c65616edd5acd8e1bb911bef753549043d480a6bdf1218709c6c864769218f0ee7ac74ef6600c04aa9b929874377b48b666b48e819c8c1c833c461ecb4f92e23f25b5fec69b89b19719893f55c5af3e5615493d3bcbae78b7126cbe50302a7378fed5f3dfc0f77d455f51d2157059d7603a25082aa958d2aac86e684d89a415f46d45055c76a45c50785e7c05352b692b2910091595a560531cc55a50}
\pessHexLine{d83f633585572fafaebf7d735d6497bd5a7021cf832e784b49939d3dcbb286577d4db3aceba7280f58d371a1701c6955df5cd6f3e28a0b5afc1e2d28fedc3245c4ea8a89b267aab8a1a4663f12c5785bbcae49491bdaaacc0920b8942713f27ab192ac24f5c179afc88af7aa707da8bc26535ab3767eeacceb06b1ae7062f15d4705515c7809df10b5a8d9b478c5e7ac2caeef7ab62cfec05ab5ea10e46767bf}
\pessHexLine{c87e097a9d38150894bce96aaa28b488c092c23d1715100515431824627256722168a9a0e39269906496bd45f74a2445a9d0dda11d29a0a868584b8dff3b070990aa422e492a81cf802ea9580129558f3d73a26846da0aee7addea8853a22c25fad278042e91488835c5debfa2426da31388ac936cde6a77017d50b4ad64a638ae09f1687a653caa5506fdbf05ded62ba38323c9598b26dc33a10d2bcb5e78fd}
\pessHexLine{82d6bc44cbaa4c835140405af7b6807b618953ec42fa36e0409a29d3a6c89554b4c19e7241dab9de3f9ae42d69a8c48d4353e7ae930807f156fb036d9fd61a610341962d8960a6e5bd064cc239fc11ff7fc32b5a7f80f75c90b236addf994fb63d99241bcda99a8839c541df12f5014692f7a2d45f9d35965c6086e630527ab0daea3632f2287ae47d8f239161763a7cfaf81ff36d6b74e09436f6d33fff8180}
\pessHexLine{57f4619c81b7a7d0deb0ad791146c38537c8f647ad76643234c72822d812d1413206cfbf4ef8700e7643e8368d059c5fa0feab5a7309c95a940bce31a08de2a8823e30a9e4c4520c6930e908133809cd9ef5ce08b87831b808562125985ae543e3f72f6a7daa93ed1b5f86cde0a56cf5149a4a61771661fbe40948356d1a3200d384741dee9491b535716e0ee7c69c01641da51c75c272f6a1021746181c0bc5}
\pessHexLine{b0b326b2a3e5cfdb6356c53ab943980a49cbf9666dcfc63ce1a17676099b796074b42bf342f1202df7bdf70b2a28ca8ea1e0227cc6660dd584de390cb16fbab2e8ac9ac67c586034050705d361ec62371f7750cc82138449f6a39593c49b38c446650fd20f685e80623244088c3efbbc6e65129ddd664c481d33b76420086a6106fe1d9abfd9712f3da5cdb7af63ac7be1fc6465620ee0981fcff7da10e53b0d}
\pessHexLine{76565061bf0ee8403760cd60b3e23b63c8d80dbed53540e2158369983580216a3d9e49eb10e4412e6ca1b1a963ffca8220710fefa2f5636bfeadae7ecee0da440593e9357c1d7e3169db5aca5d31853c851076100bb556f2f8d226d43e0560927705acde9c5ecc2556d941e439b884ef2b36087b718e018b0a1f5d378739e7fb61360c8e0602c00eb8e346c88b9acd54a8184d40d8d0866ae26ec1eef570e2f6}
\pessHexLine{0a56a44c3a7501f54787128f506e3d84153996536da8a85c4da42722e653a3fab04bc699abe79c09ba98fb154e14f3de60855fa9307efbdd3bfa80d3e82d241e346ab4fbacbeb003cdcaf3b8cd2d12c6236bb9025366817b589fb2783b1797620e6ffaa92ec28b259a39da0c4e79a143a2cb3a56e75686c9d054bd6383a1367f3b532746eeb0b9bb33f9c82ff420771cf2ce5aad2ca4ef1df69a411888c5acb6}
\pessHexLine{9efd4117d06af8f45072aca84da7f77b6d2837d654a0862c589287cd8403f49141a62eb66d42d3c7fbbec7c4c1123d89dbd7308c1b7662a44cf86c227be132b0458ab778bc4008b1b43709fa4de88fc476234fd8f223c1ef71f175dfb4db2c33e2926072d849417522d6fb29f49de074141303f409f3acea3ca47c1d92e342c6bbaa94b5f8b4db158f8a7da01d789bad65bdcde057723a710170ac4fd2823df8}
\pessHexLine{80688b90b131c0f5c87eda984fb64fcb36250882e6e2c2d345d12294544ece231384c40da3ac65daf7c5af037d004ea24d52ed6164c4623ca9c26c3da76324b627759987eb27333e01240d5c76d70d06accc1710bb184afda749d436f1014d07e19ede5a21b3da13c2ee869f0327dcbe7e242d7c9cfbbf32232c6127399c994fc20f2dcac78b714a1457af5e4a89126b4c8b7e7d4b9484417c2678b39e4c1d0c}
\pessHexLine{25c724c75a7357446ca99bd107522a77dba721c398176ba674029fe17804a9f3e06e96b656fba5f5cd28e83e873fb17a4a85fa8bb56e33cfd9e1d180cd091b370171e08daf7a47480a895d7d8be7fc86c493729efb4cb96ec24f59363714fbfcd2fc9aa391ce5516b52a265a045dda4cc3370a1fe744ed9f197b309ec2da74ca9440d764ae17276ddd3306afd98bc6bda58cd94c68f564dd692794275fa29747}
\pessHexLine{8f2a88f2c2a311c3aa87e50831034ecf43083c5e4ed4eded0a66051539a4006a1d47154bc1d909573fab5a0a9cd8c5f71b27d7b0d8843d5bbfdbdb7df7a2905ee76f1ddbb69f19cc85fc66cc31dbca1cc678b58aac7517e760afc5fd45b85ddac6597a78a8bfe7368141cbfeec6b311bfd3f03768b6c9cd1b977387bd099f5751d1c33c6b454d6bd799ae816445a3fe82b787d23aa8cef4aaeefe7da721d531b}
\pessHexLine{281caa135bc29e06ee88b64b26781bee1ddd80e2658bbb188db698852d3bf22e3ce298896660c0b546256af2ad73cc51e2ac5f87c4a5471367ded8d2d84132064707f75da7ed70960dc17eede52c8df74cc9bdf13e0bf11e62bcd75eb6c93a49cf7edbedf6e18e487f824bbfac48bfc52fe7f9ff3dcbbeb034b193be07f3c616b913165b86edab148eb471f7eeda99355e87abba10e4b423910c09f9dda6320f}
\pessHexLine{b3267eedbab8f16bc33aa9556f857e617d449638993889ba0bd394b6ec092c71540c2eb1edf66484cecc64c4a29ae39632c57bfaba6d1eb0f74276c5a57a3ac48cb61430d390e2f5e9e3bf7019af304424b84ce85db4763ce0737b2bb37fde71e0861f44f8a781728580eb2c2cddef094e45f86bdaa9c5d3416cd5a518db9643a434a3364869da0ee366cf28541f6d89a9ea227495d17d2a6a4ed075b0c1e251}
\pessHexLine{f5c2bfe2df509790cc18181577b6445e0734874f1fffad9ff9f393d3e1e37db0653c04bb7d2270bed933d27bab6f67bcae60189234b66ff9cbfeae896e3e746169e2ea16b7945eba9fb644ea87c235ad6d066bf2e4c753f03e39560ee769e38d0327ce0fbe7636d6eb3ae45a87bb54d190bfe231cf39eec02cb778f3be9f961a172f0e5797ce89698d993c4bc4149887c7f1d2314dbf8d1fcd270f41e166a31c}
\pessHexLine{77d94cef921b34d62ac153bde1826a3ded8fa3c02006a982ac307ff6fc2ee9bf504b030414000000080000002100793dca041a030000b107000044000000757073747265616d2f5175616e74756d416c672f436f72652f426173652f556e6974617279436972637569742f506c6163656d656e742f446961676f6e616c2e6c65616ebd54cb6e1b3714ddf32b6e918d06a869c38b2e043885a228a801376d1367}
\pessHexLine{6d509cab19021c724072640d8a025d055de733f259fe929c794aaef3dab41bcb431ede73ef39873c3f136b5fb7c11465a285cee8f2e2f227faa3c9f986552d69652df59b9102470e7bcea578c39655e49c1a9773a055ad74c974292fc81acd2e32a94839471dcc1628e328617f672cd3cdf57af3faed468a55934a1fe272e6a25b5695383b17a2f279635988bad9a21e99aaf62101a75c6aaa952de4da07962f}
\pessHexLine{d0817ce74c52a15d9ba01b93e4ef5669aed825b97129188e623cac30c6ff5be07bbabf51ad6f921cf7e4a6825ab971857c6954e19db2df64ffef2a08717ef68378465321c2940523062a111f6a8c66926d29220a3ac1e4ba6ca3d1c0d53e9a64bc8b42dcc2f5ba040bb2a3f2d8a7603ea0aaad814eb457b6e13886c4048a4d8dea00f8807049daec39b4c263137b6d4c5ca15aa58c8b889f2e952b1049ba2d4d}
\pessHexLine{a49db7d6dfe337f88ab4af6acb894f3a9bbd512ea7dc83d5f904e61490388dd43a8cc6ba496a8ba8160a87ef4d2a49a1eb5a057c77134ffd691f93ec03eb54c51197804f257e1c0c80bceb5a1a8b4788009184d8ab60fa953f63d599643b996949af55fa8b16d13741779f63e1c12deaa1192d064f9e6cf735b263e9c5e40990af20f4c0f4f0fe63fff5049d1b88143b0b817ff8e76f2894f3e14741533ff2de}
\pessHexLine{041e563339a3e96a6a68d83fb20ec81368d6a5eb8c568325f0e271c8c6b8f041e92e639f8d8df6c88771f0244a8209e375b35c558a7ccd70cb8755ba9b4b2fa6450c357af3dbb4328e15b8300858c8302a86bde7fe555c4edbb82f08d9c3fb0fb4eeb375187133c5f211c92fc66e39a42f9240af5f151e99839c0b0c8c192d87c2c731c6c3933eb3b227567d857974e584b9af4f4ff817bbc6d1b61ff3eaf9d8}
\pessHexLine{0d4c1fb5bf7675f33d9df405b26ce4205a5ed1b6c557a9f6b8633a359d54578f337bf274f1f4df9d35bb7988d9c8419ac0d66b989fcf0feeb71bcb8e1a8da39dd40cbc336e6a4fa6a030c8cf77d850b8ee2de2e68ab00ac5bf2503009af1210d533fc50f4c47587f176618ee9fc46ac7bfb342b0cbfb3f5f79473e01504b030414000000080000002100e4660c33da070000db19000043000000757073747265}
\pessHexLine{616d2f5175616e74756d416c672f436f72652f426173652f556e6974617279436972637569742f506c6163656d656e742f456e74726965732e6c65616ead58cd721cb711becf5374ca97996439fa39e4c0aa4d8a629844558aa448b62f2ed6167606cb4532038c00cc922bc7553eb854ca2d87f86cdfe2e40572cfa3f049d2400333985d8af292ba901ca0d1bf5ffff1c15176aabaad16176b0b7955c0e3878f}
\pessHexLine{7f0d7fee6bfe8cb3ae8493a6017f694073c3f586d765f68a379c195e432f6baee1a463d59ac3e3f22134a2e2d27060066a6e2a2d9648252458bc5f8986c3b3a7a767cf5f9f95d9496fd74a9be341167cce599b1d3dc8b256d57dc3b3aceb97c80f44db296d918e49dbb727cd4579aa342f9fa006e5175258a6b7a74257bdb0e5cb8655bce5d266e11143f53fedc3676cab7a5b86bbf2ac450b6b212fca171dd7}
\pessHexLine{cc2a7d670e873e7c8d51a8ac5032cb1e1cfd22fb0c4e2adbb30696cc0803688b16dc805a0183ce99578364566c385c2a5d67d9e7181247b48595d26ddf300c30ab8d0f95e66f7a6e2c3e61ed52201574ca0827cb84680a0d0a7121246b32a62f7ae73b3c717060b24606960924463eac1176ebd4e01b8ec22ad5768d7735f35ff80699585e022a94b1fe4a34c2ddf02b8b484289ee69b7de1a51a16dacae1186}
\pessHexLine{06ed5a23c4a402b574a0644b849656f8c36b274c166c2ae175874e7271810d6bd02890dc794259583a6a340a157c8b47486178c7b4e3557a1c4ad67283d8e66938a6c04122259d49bdf53a9818910dd3c29f7c6d5a17d0069dc4e1189e33fb0de446f5ba729f813145163c6901b975c476efdaf32812d617e83783647fc0df7f52356fbe81af956655e34f5ff8bfe87c7c94c74822c5efd15ba4def5bbfff8af}
\pessHexLine{5d11792d5a0a83e378fdfe5b7459cdaf66194423ca4ba1399d16e5400df36805dd8f528932212d1c7c8fe01582cf63cf78586340466c981954cc58cc1150b2d9c2721b2058716dc54a20f12839400eb15f02463114919aaf06ce4f25860b72ca9363087a3e719f057e07bb9ed0f51c4d5df5416f98ffc6b9a974da60b554f2429fe80bc81d814114391f7df7fdaf1c591ebe31e04531f163f095d9b66d81cc21}
\pessHexLine{6ab2e72372cc994f9b90c12dc3acbe0a79eb52805fb1ca36de1f434202f320f489e8ce7b69558f15ba4e922ff50d9eb40c54a85f277641ecf378825604d4c71a177da4f985c032a1831d5a5da288a66fe5be5b3dc52823700854437981c44f83f884eddcb31919a19b2741fd38576456042670f86b52a3805f0e2c9089584563b136617c2a7b3af899509423680cdef7526cca167b5de45d78e3e60937b807af}
\pessHexLine{e0248cb98447c01b6cc40fd1f5734c1894b0669b24bb3e04ffa04a9e6bdea80a93af1e7ae3c7fd83a8ee30f748512fa0281f25e61deaeea06330c02722f605ca0f7fc0ba0ec1ef5212cffd895e35f85bf39590fcce5634626523d6291b26f04d1059945633d4f4b70b27f512be1a1c8c34b3b49839eaf38c14f4897d2287ee4a760a37346136b5a87a1d8a5cec5aae3703b3fe28d402b2231b3bb35568d01a3b}
\pessHexLine{f0a5b06b4f49f96e5d094834f9700df07a2cf89b8558ad169360b943ac278bf1359e50d6377c656946fc009a3cc13c905cbffb67763730109b24550e4e7d52e0fdbfb2fba7da9e32f7a800e4ba00726c2ac8a1afdc2409f0bfff22d8ad56607016f1d24cbf34c1ddfedb3700b8fee127c4d5cc81ebfa877fd3434d2ff12a3a6a96049fc86206c5666de24ce9b53e7bd38bcd2daa17a5907f71f41b9ef07aa955}
\pessHexLine{3da423eab197b498484b371e7ad57cd49efaa102169ddb31a49d79735143e79520bde5ed0285976d479cca4ebb74b4dbc0d257379f2cee516ccd63a5772d9ad2cc3567fa2b115e94f8b6182015de556b26716c23888ffd397de71f2648c8c32a750b31a6b15734bcd9af613b82c95ea71fc98a32a6e7e1a5ab41d7effee13d781ece0823a34c0c0a1d8d70a092e48ba4db17b4da84528183ad33833547e4b338}
\pessHexLine{5bd8b1b6eded08a55f2e929a33ccef668be3426bc27e10a638d265985ea8e2ed17275ff6703af1fe7a8ef33d0dee8bbf72bb50aba11c2d55bd1d279630a7038dca7138a69884a985cb8dd04afade701c49caa7122b71e7f4f45027d218cbb1debce8adfb984e8d819ad13e760c4ea572476d48c5e6e3f997dca57e89464122ad1810760b25e91284534293aaf4f7a0eaa44613b57074af63b88e0f2eada9b4f9}
\pessHexLine{4471e2afbcec7b0b0826cc6f3278c4f21792d2a71ea699bb17e7a9dc4fd038124fc5fe980764ff9c81089154dc06a5b10edd089489f439dc4213d112da1215a93d7aaa58d46870e019a64c6fc8995f2376ab312d4b98567e3bda61b8bb5860b18ed3827f71a771bf00cac46cacab3e2387656af05e702dea92dde6c5fc95b36a77079ac0bedc0c3ce06e5a07b41dae00452ebb8f6866d310222b23b0effaddfb}
\pessHexLine{ab9d5570f0d80cfe289a2576e4bd1b57a1cff779c6581c0cff7bc66dc8dde8b634295cdc929dec7036216f28195c33bea3bfc2ebd8f4c8e6d9de963e8349e99ea53e3e9f06ee265ba8999ec7bc45ad4fd70c3b201a24de32fa371179e2c0d5e0e3c18cf30afa3af55cb07bda30d2c175a8ee1e5237688c1c96db45c5dc7f09dd148465c60774570c4e41dee88e69eb97cc1b78b9717318bd9d5ec27267af9fcb}
\pessHexLine{dc05fa3f39f1acca47371d3ec6d849be68fbe63c912d957d49e2efbc233bdbaefffee3741eb97effd3a7d94d88f927faff443a258c4b3d854b216219482edc061bcebbdeac3105ad0bf4f48646461fddfce6b0e9f882c6034d7818fced57e4e8eadf21a6b97683d8df12a00da771664ee24f03f80400e16897e50cde72ad62dc7f369f1bd498013259386ee759c665ed7fdcf2afe9ff03504b03041400000008}
\pessHexLine{000000210046bbb335cd030000f50b000042000000757073747265616d2f5175616e74756d416c672f436f72652f426173652f556e6974617279436972637569742f506c6163656d656e742f4d6163726f732e6c65616eb556cd6edb3810beeb29a6e825461da6c8a107013db86e76b180b7ed6ed25351041435b1b9a04895a49c0841803d2df659f6b1fa241d92922c3b8e9b14dd5c6289f3fb7ddf0c75729c}
\pessHexLine{cd4ddd5ab95c79381213387d79fa0afe684a5c20af19cc948278e8c0a243bbc692657fa242eeb084469768615673b14238652f414981da217007253a616541565283a7f32ba91016bfcdcfde9d9fb16cd6f895b12e1f72c105f22a3b3ec9b2ca948dc22cab9b82e281ac6a633dd971ed9b6aa6966c6e2cb2375401fba8a5e7b69d4b2b1ae9d907c50556a87dd639712affff755cb54e0aae9ee8f7d434e7f8a5}
\pessHexLine{412d089493e367d973781bc1adbd5c23545c5803c2349a484a8c0843e19df4d268e0ba847a682fbb58118d608ac0250f062eb982e615ba9e2b2e7cc3159d68e76d2362206f1119907f0b1a2559d9cc628c1c5d2c7a2e35d1ad792c0b6f6aae5d70d4c6921a3cda8ace41262999c692a330ceb3487a4c5f8760233c7640cbd6dc4a5e908c6e97dc53b539fc4aff7f3725aa3bb835960b15dfbe8fbfd2fb91536a}
\pessHexLine{348777dc93b9e2ad69c2639770919ea3d15d00fa1812ec5e12147883a28938a4461de01a6ddbc97ccc8411a2b136b005e60a0ae357606ab4c4836340ad76b25658553cb9cc43ca4b875fe028c040259d7b2bf57202470aaf7c1a407abb0d07240cfaae533b13c833a0bfe8c842c8e83c619b449169780dd162f7f58b647fef7dfe1a8a96223b122e18ad5af8b4319902259af6e5f55a4d312ea83c9cc24212d1}
\pessHexLine{11da4b5ed7a8cbcf09e10fdcd20ca0826b634bd7611bf574085837205b4af7979154e5a320aefb6cb7a1f9d45eec37fd1ceb23a218cd16fb7532442029c5180fd86de2f7310fe96e57011b32bfcbff506ae7f428d58c2a1fe51ad6e16e95ecaca28d5e5265a37cbdf446691f13600cda568481d31cdef63fb7aa225d2b4c4b693bdbe660988381f2d1246db7b853709f7dcfc8c488f05307a72fefc7a6e7ecc6}
\pessHexLine{d34300b36869f57bd3d0455c826b9dc7ca0d9b2adc32e371da19a4d1c20f5378708230d007b7ae0a3115b74bdc9a976eadef6a3b9ad39cf8e0b06794c2ebbb8eaf4728a7cb92a275a2294cd97e4fecc96f726fcbe69b102c353854b16f7146bb27f21cc31e22b9df879438b4c8e31daee8d68c9c40dd7d7db9787f960f5dfff4dd758dc40c4f76fd55bca64ef66cc6d8e5cc5f8e7a7988d9a343cc12a28798ed}
\pessHexLine{181abe4872f885767c4af4f59fffe2d3d8b09484bc8b9f26397cfdf76ffa2829f166da4d5f5709bb9616d3c9840d1ec44e574a3adf244d9623d39fa79b0ec66d59c29079d44e48f66445d96bf8d4a598de1bc5290db9e205aa11892425da0a07bea3be01504b030414000000080000002100182900b50f0a0000dd3600003d000000757073747265616d2f5175616e74756d416c672f436f72652f426173652f}
\pessHexLine{556e6974617279436972637569742f5265616c697a6174696f6e2e6c65616edd5bcd6edbd815def3294ed145248fc518597421c0453d81d1064833e8643c9b81ab5c5157d26d2992b924ed68820013a318a4bbc12cbaebaeaf90d748dec14fd273ee0f7549911245c9ae532f649bbcf7dcf3f39d5f528f07ded338594a319b67d00bfaf0e4e4c9efe02ff9843fe72cf1e12c0c41dd4c41f294cb2b3ef1bd6f79}
\pessHexLine{c859ca279047132ee12c61c19cc313ff044211f028e5c05298f03490628cab440419de9f8a90c3f3674fcf5fbc3cf7bdb33c9bc7321d1667c1779c2dbcc1636f114ff2907b6291c432c3db2ccaf2c55938f39f4522f3927c8c87c0fadda7b1e4fed7c8967f81eb985c3e1532c8718759ca5092c32fc71b519ac93cc8441cb561ee8f2ce3fe3709972c8be58b582eb61ed87107fe2582764b8d48dee3c16fbcdf}
\pessHexLine{c2b79c85e2474602a5643b86a60c4226d192b86ac633085934cbd98c7b67088a623104719431819b186e0ab29c8566c3004dca4308b4ca20d67848131e88a940b2c97c89bcb2d00bd932ce91db08418388e36f90cc209923a3c05f233d912d2196101b650c22d4067029f1da384630fa707ec5e592a01ae732e05e3c26cc6af60461520a44304c65bc401e586679f2e1251ec0a340443375bce409cf84da2779}
\pessHexLine{8ee793a05ee0183b45e798fc2d16515652029b4cd436d4f8923492e60bdea411b24ec8171cd5a6f6c653a518a6c91ec3b5c8e610c5c0f22c5ee012445684f2a57c3043b341c0123616a4149ffc26e51a8411c313d125b96371e76205ee511c05f122c9333646f7b434ae9814eac25b3a2985211050fe4c4cbf83b7b16441a8ae7ea3fed2d79d4d011a23c3db2f5886cb8d5587969fe7fa7fb5e81d826e006785}
\pessHexLine{7a2c46b44ac91aa411833b042357f6d50ce0ff199789e45a7dc7f87f10e613da44e899e661e80128f8f8800a32dea92d984b0ee7842f07eed05b93b60fbd5a69fb48192a82f636098a848c1443c37e8a01cde51f6e7ffe5551056b23ebf4a009fb92cf448a5bfa703de792e36252de770419adbd0a9e4ce02ddcd7faad42b8753a4b9c340485fe87159c80d68cd585de6318c09553e588a4cec2390b8fd53826}
\pessHexLine{45bccee34c207764a1f11266613cc6f357060240944bf166c45f2303b71f7e021e5d09194724d271e1ab7a917b0f4e2d449c8b156419c72b746025554e86fe59175470a5444bf206fc9c25898cdf7c890052cb7a9f3e929afff1efb6784af324090585334c27e462115ebfe245b84df700910edc658f86147fa5533a51250c8c61b86282a1193fa2ac623293011407ca7c230c113530fa9308c75c6656377e9c}
\pessHexLine{a8a4aa34d2eb3583ac8fc42a7bd71d73600cd05bc7638bed7db8fde77fe0d347275c57639413655bc0611b10de7968df054384f1d1caf77a1289ae05c73ae319af426c96044525d4f3d457f748d1d2df53d3a77b691a86a718829084bc861fa45fc87e69a3860e666e66173a8d2b9f170b4ac0ee5d15467ee432d6d87303c684635e8f75b0e8a25badb2f560b361139c142e5d38e329143a2f7988510490f311}
\pessHexLine{fb4e04a5aba420b2560921aeb18e312e8c47290fa74dbe3522bd5c7a7ff821c580726920673532b20c76d68cf42d2d2b1f38b22ac1a7a1b2ab53e4add9175b9157219f66af40e658c34e854cb3aa155314fdedc5edcd7bc08f9b3d3d4f81974e6c2d369d6c42b76ed876d87863b5d56e476f9a47e50cfb7b2db37bed487154f6dc1ad8553a265222895d1848c9e240d329025a6013c919601e6bb2c5f66343d9}
\pessHexLine{71ee320469ab65e24b37ab3a52e956d1e83baeb093fe5d7779969190ba25aa0988fa6f939c93f89a4bbd285c56fd46284298b22ef6532ef49c7ac9aaacbdba0ee002a50b7fb595d976d05b0d68fe6567b41b3a05e26533baedd215c21f84f231979494b101a90d4a73217a41c3a6a2c677d1699ae97209fb28b5ddb56d8e545159996b54e13b61b319827b5f051af1b5d74c76d09cde5829c6877bc038453e6d}
\pessHexLine{f964f9d9548ff5f7f71c3a127a1765b2758e5316b3bba394c9b849c10abcee39a03d47dbfb608ef37f60f7d56ae30b65a65c1faeb79ff559ecdcd65b9a55b7b356e41eb8dd81b7b6e7b59d8fad831fe960b65b95fde9e3ce9d4f7d858c0d51b736a6e837f76ea854ef69a891929cfea8a1aaa7b23f88178b4b6a275475804c147d857bbcd1751447119fddbda2b1fbd17d344a81eb7a0dfc1b76467d3f930c4b}
\pessHexLine{fe46ee754bb8d41306609828384b337ac811127baa330cd318185ca138136712e124916bcefecea3aec2236e1f19e0426f8e7fa1705ac647dd1a44a2d7b6452c29feb4514f468df34a1da2052fb77977a200e4cb2879dedfd6099ea95e7da0c77c4d3dbd308f20d69bf97303f79d4539d92d939a5d5b0cd53e33a2a4e1125ee6e36c99709fbfd157e7ec8ac37c93699d6527ebb1c41da19931dadee39d4141ad}
\pessHexLine{fb30ed1403c1d0ce89423e625126d2e56281b26e8d096a978e6a14e7b05324c0f88ba471ab593212d3292d9b9ff4ab3387069cd54d1ed4889eea53650eaa5a2777398c20f7224af4796313a4dbc9b644f98525526d68dbefbfd14cec18d5bace2b6cfad4e27f65cf3ec014a3f5804dbb5510d3b0bad76bc1f46aaebe61bc69046b3d46451dac1dddc24d8fd4b6f79bb739ae5c3787a5985c37cd219d5c560254}
\pessHexLine{83ef2df2509523f43be4d6a867c41945b55ec9385d0b2487ec8d26eb02605faa5f5b663b98a1afb6dfd8ed157314ea6fcdcb36b9fc27eb6ce245b53d6061b02d41e81471009bc09143130e639152eab927b7a8738d7e719fea9cad1a3da4560715bad011955f95e8b415e1f036b412bcdf5902f4a8b9213532f5262942270ae5af989947545b4c2626dbd55750c6a99aab2b3ae0144a79c892a7260bef8eee61}
\pessHexLine{7cfd700b813b1f70377501985332a19f7b170519bdbe40ffa8c9e47d4fbbdbaa50f54dfb5751f5236fc3db111d62f0bbcf14bc6bb554c75cabfaa821186fac8f76cd02053fe51aa73ac35fd539ed73e7bef1d1b256cd751d452ce72a0b8d1601ffd0ad622729faab2eb1394f8d92f85ad598f41b81ba996f5521d59547f647e9a89459560ee53881fed16dbb2e6e558d1b4f4da73a52617963dbae7f742b8b81}
\pessHexLine{c40f589ad93e5773f1bf796ed4218c1df6d991e658bdab090bce22cc03437a3955bf6328d9355cf18024a2485f8cef2d2191aa773e44e4bd428b1dc1ed4ffffafc013f5ed9274f6668c1d41b952a47d82928824959f47b1e2844293475998a69a57cfeb0c2f8f79ae3351f290f4fb7cca8518a15b82da7259fc22307756399fe6ab952869dc3aed453605b0772141fd939c46945a4aebaaf5df3e0c65364b7c2}
\pessHexLine{d1ebe6ec840dcbbd4e103a8dd05ad21c5d532903f5ba55eabb88b5dd25478ebd1d9a9b87c37a09c94d9db55ff671f4ef11caecb95d44c5256a63bbf956866cea28226762f9f983794e611e6feb3215835462bfb7016c8a22e8973897f6cdea8697638b87e4e58779f7f45c7c97ccf0709e91ee5163d73f1c4790ecf27c7ca737fa9a1e8f9b3a748e40e09bddb2a7996ea5a3dddcb3461bbbbc3b6b45bcfdf917}
\pessHexLine{458a526ce39b89b4e0d299f5afc4a92fa8eef745812fd3110efab2c0fa1b017855dda97c91852e395f78a155ff05504b0304140000000800000021001494f35837040000110d000044000000757073747265616d2f5175616e74756d416c672f436f72652f426173652f556e6974617279436972637569742f5265616c697a6174696f6e2f4e61746976652e6c65616ebd565b8f1b35147ef7af3888071229eb}
\pessHexLine{2dfbc043d02285b0a04acb16ba453ca02a723c67138b197bea4b92a1aac423bf935fc2b13db740ba29b05069d5ccf8dcbfef3b9ecb0bb6347563d566eb6122a770f5ecea33f83e14788ba2e6b0284b48870e2c3ab43b2c387b89250a8705045da085452de416e18a3f835249d40e413828d049abd664a534783a7f5025c2edf3e5cdddfd0d678be0b7c6ba799f0b5ea1a8d8c52563952942898cd5614df14055}
\pessHexLine{b5b19eec84f6a15a941bbe3416f9975401ff412b2f6cb3545606e5f977a59058a1f6fc467babd0b1d659501bff4b8097284af58bf0cae8b3aedf088f43c60f33ffd614589e35bd158d099edfab8d163e583cebb034d4ae29f98b1aadf0c6327679f111fb1862754a6f000f427a288d142578f333ea884a99ea4ebd3a103e82ac2c18a28bd26467a40cd6a2963445b60029b4d12a06c8612479791b647407e5a0}
\pessHexLine{32c42d0a9eb822ec26c4e0501ba77202f3104f581f5ed435b12365e7f08a7ca431b6a0234f3f8523c2d62d6353db39e95a384ab5136540f739c31dda86fcfa56e8a9de362e55e91ae7b122d67ba128bda280aa2023e51b10a96a9ed8aa45858e1480e3c91eb38251e7314bf0624d1a7098dc19db09abd29bb7ce042b3122ec801c37e8f3ef39c4ff13e8efe0adb14296e9ed8bf42bbf1f859126d0cce670273c}
\pessHexLine{998b6aad303db795655a40b27a1721bea040ed38eb8e8720d17af5a0622534d542d14b9710b0f826289b41b218074aa316ed6469ee8a46bd270c38d05c5af1d2602bd11e7e35849a8cd01b37c917a3f7e3a1b4bd4c61ce80fefdfedbafb4560a3cccd223c06432199973d731ff882603237922f194f7a41c845fa6214df99e5a6d8343ce35e5fd30e09a5ac82525c3a3863856b4f6888a1bded1b70d308e30bf}
\pessHexLine{8675c36268525e3ea727bb879f4e878a6956f8e6351965354eded35a8fe4908cfcba165c535519fa652fc801fb2c32d2226101a65d062036160983bdf2dbbcc90309eab4104f233f4275d5455df834dd7fcb84211c3c2d035aec3b119dc177f2178a8f1ca61d49c7050ed37dac3e22dad179e7d4b1271e36701fd6bea991e3c1277a78b0664f3a2f43a55b520d735a513bb6999d1e351727a0ca1e91795bb18b}
\pessHexLine{fbaba40d467b6092d7e9bc1b52bc4b94eb9081def0b9a6d5f7dfc0f34400b517c37507fa39652531ddd03adcf575bc6703387ae9d35c728e29ffb4070f48493aa2d5a9bfc3f36ba55b2c09bc87b285b09f3b813b1b50c8304774a26992f6cd016548cbb95be645bba6e37e8e77755a219429caf9c48dfd891b2ec2fe0a1eabbbc007ba03e2b70edefd59e2ff5cd37923a44a7f8c85cea913aa73f45175743bb6}
\pessHexLine{f7e129753d15bf268410ace0fa0bf8fbdaed84f0213df4341e129ed2fd14f65b4cf792cc9f16914b8996dd3a7dfa213c8dc07a50795b39c5ae047d631fe2e53428225f87a877ca1a9dbe8b930888fe6d9babec351b45ece3cc1ebd6f5e3386ba887f8f7caafd01504b030414000000080000002100f0b5cf5ab3030000bc0a000047000000757073747265616d2f5175616e74756d416c672f436f72652f4261}
\pessHexLine{73652f556e6974617279436972637569742f5265616c697a6174696f6e2f506c6163656d656e742e6c65616ecd55cd6e1b3710bef329a6e845022c3af0a107012ee0284611c075dac43d058141714712012eb921b9b2b781af7d803c629fa4c39ffda92dd5688004f1c55ace0f67bef9e6e3e982ad6cd339b5dd0598c9399cbd38fb097e6f2bbc42d170b8d01a92d183438f6e8f15676f51a3f058416b2a7470}
\pessHexLine{d108b94338e32f402b89c623080f157ae9d49abc948140f68dd20857af5797d7ef2e39bb68c3ce3abf1cee821b14355b9c3256dbaad5c858d3ae291fa8bab12e909f30a1ad2ff496afac43fe922ae07f181584eb56cac95605fe1685567f8aa0ac61254c50035f37f4ffdeb4b2c607d7ca2fa9f21d7e6cd1487c36ee4a74b60dbcd8f8654d83a894d9f2370d3a11ac63ec74f103fb112eef850c34dba17b0fd6}
\pessHexLine{80002ddc9666dbec3aafa4d0f41d1332366402416e32b4643314b847b8b3ae82a6d0c48322ced8721b50dd7443e828aa4a55e71866a56c9d8b2d790e37c49210ef0d63205de161dd81aad08498c06636495b371a6b3a2478c0773e60ed39bbb6443715546c07ab856f50869cc7fbb66e628310bfa885f87b2c5e8a46ac552a5179308855647aa4a311357aa2384e917e440166ac8915b541ac89e51ef374d95e}
\pessHexLine{38954e3e6d45204c96f00bfdffd556a81fe0937542ea74fa26fdcae793205f47a8d228c8e95a040af2b675327e966af2a421b992b9e0f7d89c723cc4a12f12cc98c648cb29730703ce11db61e8380cdb6ef23c490b5444ad9f0f0782a82c2a8da31639e6b616c1a97b98359a808b537a5cd14849281de5cae70ce86fb6b6554721ff861932883d6c396e0e33347be5ac29d714337f6d023aa26348b49ec33267}
\pessHexLine{4ea979aa1286eae6bc143c493587f3d1816bb509fdeee4f20e85a42b0096e70425fdf6b4a64458ddc1fb74e109e49893beb17e9f79b0e5e4439ed1884e6c40d156e21e89e885ade3da9c10dfa56e932bde37b45ed4572da4b34045aab856872744f94cb87191d7df644acb31e429fa9362ce21bb8c27c7d11c9d9e223ada0aa4bff5ac1ebbad2c15686c200c49b442540687b5258085e9e8056b90e034b2eb9f}
\pessHexLine{b089d0fd27acafb009bbef05d65ccc14d67cf20cacc9e908acc9f6612a8de91999bea119f258ca44ae03094f7a6fd420de4991ef14d53355f84cf6431a3fc5bdc24d469da4b45fcd63fb0f7ffff5b96f66d8e30c2277b85594db3d642cbf746cf911a56a964fe03838bc4144fb293e1355a47db669cd5474e0fce7a33ad5df5074692a5573b8dba143b2f44f0011a26f8197b3c79422efac60b7f8712010d07a}
\pessHexLine{04d29b49f674eaee0aa36e7bd51bd20f498844b46307e843a7d974fcd1fd07504b030414000000080000002100c63ffeaa18060000ca1a00003c000000757073747265616d2f5175616e74756d416c672f436f72652f426173652f556e6974617279436972637569742f526566696e656d656e742e6c65616edd59cd6edb4610bef329a6e8450a6c26c8a107012ee01a6e61c04dd2243d1585b12287d2162497}
\pessHexLine{d91fdbaae36b1fa08fd827e9ec0fa92543eb2f4a50d4306c49bb33f3cdcc37c3ddd1f3d3e442342bc9174b0d936c0a2f5fbcfc0e7e31395e236b52382f4b708b0a242a94b798a7c95b2c9129ccc1d4394a386f58b6447899be809267582b04a6204795493ea75dbc064deb052f11aeaf2e2e5fbdbb4c9373a39742aa59670bde23ab92d3e7495289dc9498248d99933ee05523a4a67dacd6a63a2f17e9859098}
\pessHexLine{fe4008d25f6bae995c5d709919aed3b7c84afe27d35cd4491063e4c09715ddd7d23bfc60b0cef03310a66f4a966185f576e33f318d7b6c7f2d5956c602c9f3d36f926fe1f29e651a6ab27e8ba77742e6a0cc5c69ae8dc503c2a758b10aa159ae14cf58096aa534562a492e6f51ae883f4dab15b8025603a934b42ff30ec21dd74ba74610e3784d2bac698801cc9b6850322d649abca72d99a8959626734b1235}
\pessHexLine{e3b52239a223af17279073f587e064a833a94e2c0024c42461ade750b14c8a642e728e2a050249bbdc428e0d2161d29aa91aa389c3851495c34655604a4d467a105247dc9adc57540c18c7764096a416b5d7cae6540f0a9dbc0df3690832a5a8749099872a0a50c248d2cad70695ad2a06aac18c179c00928d056a2859bd306c812910a050405ec8903b576b05119b144cbc01cb150533b0ff7f163996d376c5}
\pessHexLine{d3c2aef9577e3501fa9978cb63b27e655c16ee9628913458c7a9a1901805a3a2b01162ac6fb914b5cb9ba38530da7adfd86851e8291115e446ba3404f6f4d261bd0792d0281bcb0e479319f400a557fde57ffefa1b7ade0e3674581da700a9e98582009165464a5bd4b612d0a6b15c0127f078cf95833cac8a00312898c143260cf17506af987e74581e4ab6b27ecf5a365dfbf76ea3dbe2e31f174914fff43c}
\pessHexLine{fa3cceaf573bed1480e75d44088853da4f62c034294c0d3770f67d5ca2695ba2d310aaab96c9c454ea79d4038cb2b11035458765192a157a00bd5f487292883c5fb93a0b7cae9c2b3e565ec5f14215d17124587d8f8f10ae88d44f052e1820a403ea46b2d36992dc32c95dfb788813fb44213eb6bb5a501bcaf2919eba92dfda62ccb1a066679db48fe7c20770d89b664fb69418d898f99168f97ed2cfeee6cc}
\pessHexLine{7a50741829684368b416ec06eb6d3a67c9f15269010c73380c55ba29a3303b23b18a696a29ce1bdbf3e8938f902e6c2e62de92bda1ead044a25d5e5638e8dba47d59c5c2631ce84e2de33c085e1f930d41e9c1d54e305500bd6647ebc60e0c59eb39124f3a6d002db0548b006c3fc2b8fcde9c04632790f2dcb5e360e2a17b2acece80e724c2f56a2be60e1f1151f2fb1bfc60c5bb4e2f8b121e5bc3f49b3aa6}
\pessHexLine{ba3f7675dd2a3e39c194be7f7482e43d7d56687fb37802f66440bc11ad859ea641c2ea8ce2bb55d859eea4c73d9faf228d940d29e224446bf20e7e23fb375efa6457e89db19348d7eed83bf1df6328c3246165af60eb93371d77578746dccaae233ed07c84183a8dbb47d1c3d92d0c0d9374cac032e69d7dd95d74fc67ebb7dd0d623c569dbefd687a38457743fb9949c896747dc01e1bfb86d29217fa7578d2}
\pessHexLine{c1644f1f42ae7afaa1d7d8e0596fb1e7f3beb6fbfd61bbe933b819f0f1bf54c75c5bc7b17789dd50cb63dbf7abef23d47300f1652a9ad739de63fe468a9c0e1cf4089b5335d2d5aaa1e7393dddb47bfd54749e96dd8ad1291f2d68fba4749aedf370ab9e89c3e7f64f3b75d36344bde7dceec10f8e8d46df3706985cd36d3615c58f35c4cef6697f98e7c16eff989316a2cccb41d1ba38d3edd154c64e0d72a8}
\pessHexLine{f1de1dc3ddff67f1929d5f58afd6c7ac81ae7dcfe9fd1ea148d65f66b7b78a9b5d79eda65217764067c7499b6a7cb0f3ab9777673f702c76cbcd40f62ef8de81f9d10fc5deb57346f42346632f2a94f5303c0c771f3b92a453ed520ab370d322bdf4d3bb12357e3a1b0a93317fbf29788d075c3bbb4c407fc4b7fd6af1d5ef5003805b2f2fee3aba3579d1d1db6d5873ab9f385b464df8f640f9af020c91b6bd}
\pessHexLine{309f10d1b2d2e47e4ac6ecb70775ee26d46edee79ef6f1d02ce48ea0542c642f10f07f9a446f292e8dcd93cc36eb93d6bb34707c00763ad673a9c54d46cf4c070c340e60d0682b4812ac73f767c360fd5f504b030414000000080000002100ba20835054040000cd0d000046000000757073747265616d2f5175616e74756d416c672f436f72652f426173652f556e6974617279436972637569742f52656669}
\pessHexLine{6e656d656e742f5265736f75726365732e6c65616eb5574d6f1b3710bdf3574cd18b84c8ebc0871e04b8802a04ad0137759de4140406c51d492c76c90dc995adc6017a2a7a2cf213f34b3afcd815b5b65cbb490dd8bb5c0ee73dcebc21c7c7476cae9bad91abb5839118c3c9f393efe0d7b6c473e44d01b3aa823069c1a045b3c1b260975821b75842ab4a34306bb858239c14cfa192029545e0164ab4c2c805}
\pessHexLine{5949058ee697b242383f9bbf78f9ea45c166ad5b6b63a73d16bc465eb3a363c66a5db61532d6b40bf207b26eb47164c7956beb59b52ae6da60f1033128de28e9b8d9cea511ad74c5252ea5c21a9563691527feffebcaa702bdc2f72d2a814f27c82bf93b7752abe2a2e2227265c747dfb06fe112ad6e8d40b0edc23ae95a6f06028d934b4919e02b2e952530e15a4e09c5a6f300d7da9496b199025e96d2c90d}
\pessHexLine{254f08dd2a27d50a6aca8bb4b021ec12b4aab6c0978e52de18bdf1f3d285c996b2ab0de006cd962510c5a3335502edd86c7d1eab80193701af491342fb8fcebf103fd38a409cd4a260cd2d736bee3c8786f640ce896ea37535214589aa2d3d01da0ad28669950d5078d3d083cc6b2e8c86852e25da22c84af11a2d4915f3780f92a9b4f2945ac71724568b810f631b6e64f8f221c6f947eed0022d5ca18bef53}
\pessHexLine{f0cf9f7589d5c7ceea17c345d5db75a329c4b768bb733dda8f0f193280b35d54320158c869dc0796134c33e30c2acbf0b417cf05851646c5fb189cc31063f8fce7a76744eec0c2c30c720a511e734daa9cc2e7bffe800f81120d5e724721acf856b77e9892751ec7c1e823818f4815743a8478e4d12f66d9f77c0fd1e178e2d70e425d745add2d1d1722155ed05de0794a4b21af8e511e81c2d227d232c18e8a}
\pessHexLine{1541e6ee0aa1a9ce24e1e0782f0ca134be5a143265dd13874e220f452296ead70b840e980f8482c55a46c804d10785ee0023373e9644b2e654edbe06b03b43af76949e1837dab94d4ec8281d029ddb07aa2b852ed426f918f081610977188783b817c6ce3cb39a9ec2624b965295e970ec795f4bb7a6995ba0a339edf7f47bb0c401de0e884d865bdc21bc0b2ee83e5f0277ba26178997a04bc8c66f09c9ffdc}
\pessHexLine{c250da1e146fe8d0cf3398cdf70bef4a61b7745706fb2b6ffd7689ddd2c52e24bc9efd1407f4ecd93e75db93e469d2b98a71c0da372cbbdb91ee8f6df833c4e2f136bc8b982104670f851e5a5f2ac97fc06fb8a18600abe196fb1b3f7edb0d4b697fd3521d0e8c5873b5c27f97aa5f7f9f4c9f253f8f507bc0be57ea7095bc986b783b08fc84ae93bffd257f450dc8bbce6e59456953b3e1f5965ff30773f2b4}
\pessHexLine{fc470f31ed545d7883e585d1becaa89a169402ebb0a112a6f52ebcc75702f5832fc34e9e26c9d5246cdfb67564135a97b96f0c7dcbf21f34d83bb8ca301f2b436a298f426fd6f7927bcd175068b45ad1d5ae43576f3dc5beaff44d74094901febf00df20d6dc197953003561a9a5ef4e736ffe45877887d49fe1a9917bfc11dea93592196a7abca7e2eca8be2bf2a93fd00f5f50c362c97cdd77f3f500dd71cf}
\pessHexLine{18aad2ff3ed0bdfe03504b03041400000008000000210037232a2b060b00008f3300003a000000757073747265616d2f5175616e74756d416c672f436f72652f426173652f556e6974617279436972637569742f53657175656e63652e6c65616edd5a5f6fdcb8117fd7a760d187ece6d6ca9f873ef8e0a23ec76903f892f4923e05ee822b71d72a24512129db5b37409f8abeb61fa11f2d9fa433438aa264ed}
\pessHexLine{4a6b24017297835712c9e1cc70e637c3219f1c4567b2daaa6c7365d82c99b3e74f9fff8efdb94ec585e055cc4ef39c51a3664a68a1ae451a47bf885c702d525697a950ecb4e2c99560cfe3a72ccf12516ac1b866a9d089ca56d02b2b9981f675960b76f1eaecfcf5bbf3383aadcd9554fad8cfc5de0b5e44474fa2a890699d8b28aaea15d06359514965a01f2f4d5d9ce69bf84c2a11ff041cc47f2933c3d5f6}
\pessHexLine{2c53499d9918e8aca70c3b4d125997262b37f12f42cb5a25e2ad94f994a1177c2b6b13bbb6f8bc00095324f4a6128a1ba9a61079212a73159fdf562a72dd38e879b2846363768937366e5cb6310a070876264ba364ded28e9e1cfd26fa2dfb59a6223f5222e726bb166062243f4b64a98daa1393c1039325abaeb63a4b78ce72e25a47d19b5230bd2d0dbf654609011668842ab25268b23f71cb13c3a49b6ec1}
\pessHexLine{4a3b81b816a5d10bfb0b634000c6cb342a78a224d3067a6993251a7c81d96fc08ae1197091815788db8a971a98fa915eadd55744b9e405302161fa529a4883d3c0fc5a14a00ca0c7a4024ada00e1b75c819a44ce568a97e04a9a71058c91fac17f40d834d37f9319f0d7481de9ad36a280c17e95184f53d44cbe05a5195903a194e90a264579d94d060e1cb357e5b550e8a1654a82c012e4228dac5a48b745ad}
\pessHexLine{0d5b0934e05c14a01420b3da32505e0ddabe910a66712e6d6582f69c979b9a6f444c0e8c826b000511ac7c8453944c27f093b29fb24db3ee1a17fe88393b6f16300364b9b513a35add5a35d32cd8063485137fac85ca5061204ecf226206bc34ce58a6683a40c2cdf34ec0c812389c6db881f1c7ec8ff04bb6376733a97892d3d737f4e4be1f470cfebb23e782b6d7dc7c629ffff5df464aeb3ecc36e3f7f7db}
\pessHexLine{4ab067ece64a28014351ccf7a0b5bf0b258facb96529fccdcc16d718159a4854ba1183b230f60f18d09b7f663bb0e3212e80e57b025b791b09ed68c71c3a905b66a770ec8c869a8a24079bb4fa065ba82ad02ad98be70c42c2bac7dbdd3ede3e9132199b5df3bc162da38870834c1e28ccf9ad486ae0dedcc81e7880f1821143e0724ad7e8a75ee1deb19c5c5a7c7c9058b9581b1b3a27f27da07c6f737430de}
\pessHexLine{916d5822f27cf86bae40720e54d40684ef1916a10dbbd305023675f1e2da08724f5cea0acd063bdfd706d1f0daa8905b04937ebf36ca30378fa5376f46ae64ba1dd58c1d3aae414bbbd16003bb824c05f597695661cc30867037df869106de3c0e7b70d6f5aa6f315543f70e6de08c4c870cc13e86b6e484a48e17c356e56980aa89ca8e7eed0c2dd5c9763a6a799e3fbf2ed34c3be0781ecef876823d044ac9}
\pessHexLine{07e69e422254588f865fca63f6a279ec7016dbe88666d19daf6d6842023bc471df6d8b95c4a0641312252a012180bc774ddeeb20180dbfc57d83d1523c0889da19b41d389fe8551e970e17f214332765bae8b4865c43deb874a2f4317ecd8b0c7c2bc32f89829d05ae1c355a9c6e956007bc5512a3f9c35099afc0318fd93ba360165004b86ed5aac5323d512f0d4d2401635e8200961ac6feafa8d930c7b419}
\pessHexLine{29659a980261aea465ee6dc8e770dd584da3ce10e91fa2439a2d50e1d7b3a52093ecf58fa26bae32be0251efee657020c86006f70908ca1273acdad0506dddd866a0af20a1549582501638216d2460370b71562893ad33daf5122b31bb800915eba4ceb9c9aadca7738827a4f43f7c807d82d4e2b249485301be2e9ba47726caeb4cc9d2a199633ef61cf1106ceee79ffb970dbb4453551eda6e93a137a98212}
\pessHexLine{1bd80a094526b45ce0ff31e4a34b76f27bf62cfc48a9208c2cb065860f71b3ed6281a4f3700ca65941ca8403e9296eb5140e658f6d1cd9d11c52b6994d9b8090b9027dff25ceb3b5f1c292394f20eba37cc07537b2f5a214eac9197f2f9e74e7df2fb6a3c07ab1aa4b62a2669aa0120688463bfbd4c0fe1a0ee950ec22f412fe5948258cf4f2cf2ec09062b97e59b2d9ba76918066b5604aeff31db3cfe73104}
\pessHexLine{9234f79a20123c496a703f8e895b296ec982e8f771d8d440fc04e5b418b99ca4140b22af5d51c167941226570afd4d2f18ba725652ae4b4e68328018bb1741f4863d2110b590eeeb0abbf183b690ef15a2e3c1303ed30d0a1c12ec6601d61db3b39c6b4a8cdf5404afecf804bdad325bd73bf11d3c1a9f753ff5c7398843f360b3a676159fd35e79167fb4d2f4180c78ea4f3807822740b1e026b9625e64dc0a}
\pessHexLine{d1527bf8fa7069df3bc8f58190cb6ed4f74ce286de03b0a8f5d33858aa3d94d80f3fd8d113fbdb892dbeb5464a367a088121245bd2bf6f27c41e28ea6006b453e5a1db737680cc081f800546946ee66990656163b20a5a706aa1ae8b7421d04de4bccbf810401db2f6516733e20a3e2e83c912d02c08b256e00abea21026f30bf222441551d605cd82fb2d58146ef408669d496d7e6d901516da1f04551391ea}
\pessHexLine{e900508573c7b87bca8581d0339b865ff3a9f845cbb6d7ec43c71feb3d065ed3c61f845d5f43807d3954f8edf33fff17c2d418f1f943c1695c460f4d9ffffd1f0b408b01349a26fd7e0c1aa511a64c29280be62f93ad3d84f9d1d6df868a6ffe98a4d6a2adb6e1be4eeacc8ce74c744af56b0320120a4fdebe69e2040f038014d3c397c11f6a98b54e6c176f845e58273c60d85e401aa53019916288e1daefd3}
\pessHexLine{be8554fb506ab0717680dcc358652b6db620368459fbfacf02403b44332319d65449f6a3dab81d10acbdb857a50bb68274c02b57f64245e7d4a6293895bd8de46e4823e236dd3bfe06c521da9bd9dadfbd4250b70214eeac765679c8050211fceea1fd76bf98d35b96e1aefb1cf1d069f7564af66c4c7aec7533f8c36a26d625ba2c4fda5c8c4cdf1a3bd5751ba96c91f7f89e8283baeb21f1b31d36add6697d}
\pessHexLine{084fcbfd117972c5cb0d5da6a05b19c115866c551bdb10dee9701ea3b3a2ba64ce5f725114bc2dbc2ec16a6df41cace9b019b43717044eac4b84b7034e1aeee7bebc7dc29ee177b5ceddfeaa5fe7c974535a0e6a44fe9463845d1f0a0f3d58de2763cf294186b04a395ced628fd9ee1a634701eed2cc23ddbb7f838a40d0f3ef724da7175e39ddf2d75eb5b426dc3b9b88a69f204f53d580b3e09aef2e0beed0}
\pessHexLine{85b353bcff838ae85c247ae49580cdbbe5f729f65790bf4ddff7cbdcf60be5fc99c2dd0a3c3fe5743b279578050a6f1012b0c16a1b559784969c25f66adb236df3fe118129fa7e2d896d689f20b2ed18ca4c4a4044eaef6328d42712ef00e1859f0ecce9e6c897427f0b08980484d797acfccaa5f5faa592c579ab0cf171e9d7e17bdaa8c468dfe7d760e894b8d98dc2ee7206b507c95e23e4d4dccee35a77e0}
\pessHexLine{e8861904586d61a8bb43069cdcdf0f419cc0fdfe3a6faf42357ba1e6632ff5c1c7577fb22ff00b1dd1e2d987569845eb850bd77dd1f4bf0ceeecf44eb6f04f4b90efa078097b672cd8d9dedd6b2b530fb4d2f0da44479646d1074bb433cfea4ab593a8ed7639745b60c77e841e8132be4ce6dd0d5ab85197bd43f536917ad0624495caae510bd6ede51ab3bca54bdd966d7557b3bbc2ba98bbec06ea72e7dce4}
\pessHexLine{20c6763a76c72983872a44603e1faa62c6766266c934a923c0a0230c28590d0d98c7ba2e06bcc6b1e37da6ccf2d03fb0b86cfb343db3ab76bdb3ab4b8bb32f25dee0a262b3ab2c505ab58170ea528c7c6b217577657b0b9a4d37fb522ea7f356d7df1bc80e2d640f31c7cf1bbe23c42461be2862f6297e6bc49c28d1386236d9fccd4ec2bb11e6b2c3d79743d73dcc0c58ee925798534d67b487cf0b4240c4ab}
\pessHexLine{25ee95dd2ba0947b7d09b928d558b084bc4cc5fa50401fb1950898a73ff76f31e1c7e092fcff01504b0304140000000800000021000343972fc9060000a31b00002e000000757073747265616d2f5175616e74756d416c672f436f72652f426173652f57697265416464726573732e6c65616ead59db8edb36107dd7574c5020b5015b49f7a10f1b6c517bb301026cd2db022d1078055aa22c1632a588f4ad8b}
\pessHexLine{7c40bf227d6cbfa0effd947c496748499665d1f65e1e12dbe270ae67ce90da1743ef32cb378598251a7a611fce5e9e7d0b3f2d227ecd59eec3284dc12c2a28b8e2c59247bef7334f39533c82858c7801a39c85098733ff25a422e45271600a22aec2424c514a48d0b81e8b94c3f5dbcbabf7bf5cf9de68a193ac50e7b52db8e16cee0d5f78de3c8b1629f73c31cfb342a300937a311fa533ffad14ba7afc8ee9}
\pessHexLine{241553ff35d3cc7fcfb43f167a2514f7f2c514dd8096d8753613a17ff5712196fe6b1e2bcf7b317ce67d05632159b1819528d0eb28c22015c7c57759c4d3a1c0f8728eff490d59ce0ba64526156412a66236c405c12484d93c5f68b3c4d2e19429a12065539e2a1fe026110a338cca6d54808b2a6105a665ba813cd92811b2144251840ba1214f59c8e7648ec908124c3c2f86295ff2142d92a31e9761160939}
\pessHexLine{53bec995e22119f63cc9e65c612178335fbf6254231b14c53bc4686bb7a7688ee25b439c15c0b6be502a5ed984fcc18b8c3c9e674a83123329621491da07b4fdfd07bece33c52750663ce231697d6b94de4938072ccb27e81955e7f0067120fbd51738bff000be7cfe5bc210bec17f24e52f593aa0c464733e635f3effe355d54cf97cce6aed01ca1db0808a017ab52bb4da27d570016d6be8061471eab223e4}
\pessHexLine{ef94e0256f58433b0b69b28e78ac96b7d67a141abad1a78fe9067d1152631a531e6bdb4a90e04396e7e9863cf6f95ae3ef84a19664499bc24cce8a513133abe423c9470a010d1f2a331360a867890b2655b6ba97995c72c43cc33ed43ae555a96d997566da109ba140207dad9a186ec2df5d5cabf5ca6c2168354b4070eaae719d19fce2a1620a64e2c8f7e9164c8db749dfdb884b7dacb7d954d6a19df2564a}
\pessHexLine{077bf14db6e9ed74bb2d1f9c807ee3f79eb72db0a2e376db13784ec078938a1c596bcb7091d59fc58815277fb98110a33ea4db66989a1533be2d906dc175f9bb7706b7b6259a3f6b0a581b94dfdede022d6c7361759ad61d188544f3ebac08521de85516e4d90ad6be50d7daaca24112c0a724401fb6dde821065feeead04f1afa9d6c13b823dd816347a43603d5fe72d3da04e36bae343ded357ba3a4a82a94}
\pessHexLine{f531494c57c44311f1da2503f706f1840993335eaa3a9cdffe719f1ee111ee2f56f0810a516e0fb08c03683e280b4ac8350408df94bbacca807f0cec3792e06b166a824ebc9090c0c5775d94dd2b1b0692fe00b6821b08f1f0a2207945cc7fb0ec81e2697c00e58faf7ba30475e99fad4f10ae6a5c3341e5f3e44038591cc826a7deed6319834c241156b9f4e5cfbf4c0d5d0dfd48981fc59433ce01a09fed60}
\pessHexLine{ab408f139433965628fba121a8d7b55b0b196769546d32c8d4f7ecbcc3cb648d3e1b2d440cc894cac2414d8884d3ed2f3ab6b932836c3f6fa6a5712c393935664f9d18bbd9e465f7516f477edd7f6cd28c5667cec8c83e5d1d12ec1fb47138e1f6e7ce503299edb95deeb9dc98d8213daa67f36fc0ecf9d23980d7eff0c2743f70ef4fde36b2f7dd308781a1390c005e7fe6e531e1805f3fa2d421c7cec15ec1}
\pessHexLine{8c5c6fc7c315de7538baa5333c5f13564c90568139452f3b9f531e91f4cdc9b9ddfeb590a9c311a9ea8c073b7d63220aec01ec016c62135265b8d122f5a3ea02b29bfbcbf73fdc1c45412833dd02028e4ebc6ca4f0204088d8c9c7a55edb60788d90fb81e08597138876d257ba18ecbb7ad7ed2acd9f907e55cb34804a3e741e2a2bed2d953dc7f36e0e2f85e9c6b209ca234288ca4f49096efaefdf72462548}
\pessHexLine{13fb43b746cc45154d79a3b9a815e1f195fb6a832c8219e80fca09d942eb64d7d4a41338f7ee5b8abdddba4e2839eb5362fef40eefaecf4eb33b459a7ddf46197ad86efa2e91ee8eaf72b1dff48e8c5858bab3e2e2863ae92dbda489a8c2855e0765dc6431e2581c650d6de5ba896354591bc3a914f7001a19591e79fefc98e0784b385d87b3359d1dba68671b63d019eeddb1703f954565db9a8e768b9a4cb7}
\pessHexLine{4be393eaddf0c469be778a50377f6d77ee50d88c695e3a004f5c174b45f6cd1523b9cacc3d6e04bb962f6a05a7fa7a5e6d7908e58e9a9ccbfa064fd5abb8e9e3021adf3ba0f11304346e0634ad022a87052161602b35b0f10d0e4f17da3071d18c63c6bc829c89825ec40f23a1b490a196b81156c27c72e585bcd022de9897913a2938b7efa2d07b84eb2aa1bf12d05243272c08c9467e9555a10ecb492024ff}
\pessHexLine{b860a9d082aba3a4e798716ed6b33410246cda268246c61fc412f79d952710c3cee03c4dbe3945bb4913834ba6ed697a48b47baa360ae01cacc7caf0f45538f856a38919a787e493899b4676d9b92771783dc5b98c9c7fb3c135ef7f504b0304140000000800000021009bdc74e7c50000000b0100001d000000757073747265616d2f5175616e74756d416c672f496e69742e6c65616e5d8eb16e02311044fb}
\pessHexLine{fd8a8dd290e27ce88a1474274481449012f2037be705afe4b3adb58d44be3e064529a8dfccbce93bd8c67453b9b882abf90d87f5f08e9fd5f28129191cbdc707cca89c59af6c0d7cb167ca6cb106cb8a63a2d9310e668d5e660e9991325aceb3cad45212b0347e16cf78d86f77c7d3cec0588b8b9a37ff2efc665aa0eb019668ab678054a7b687b2a4a8053fa8382f93d90729007df702afad4ba1d465f49726}
\pessHexLine{9122e4e5878ac4007072a4cdfdd77ac2788efaf8d49092deccddfb0b504b030414000000080000002100937d79c6820b0000762800003e000000757073747265616d2f5175616e74756d416c672f5072696d6974697665732f4d41552f4164646974696f6e2f4769646e65792f4269466c69702e6c65616ed55acd6e1bc911bef3293ac865b8a6c696365923dad50292627b0d682d5996b1010c85680e9b6467}
\pessHexLine{87d3b3dd4d49dcc59e0204c935971cf71220c913e49ebc899f24f5d3f3cb194ae6fa121b90c499eeeaeaafaabeaaaee6e3bdc1a9c9d756cf175e44c9501c3c39f84cbc5e4dd59992792c8ed354d04b27ac72cadea8693cb854a9924e4dc52a9b2a2b8e73992c9438889f8854272a734a4827a6ca25564f6094ce8487f7339d2a71f6f2f4d9ab37cfe2c1f1ca2f8c7587e55ae24ac9e560eff160b034d355aa06}
\pessHexLine{03bdcc8df542820aaf5732f3abe5713a8fdf7a9dc6afa48f9feb3b35fd464ffd22bed037c6c7df183bed997461f5527b7da35cfcf5f1dbf8783a854f268b5fe869a6d6f1a959e6d26a874fa4576e7729a95aaaccef36ffcd12c6c727fa79aaf31e09b884c96005173fcb1233056b9c684f3ac3bbcc5b93a6f0ecc2028489ff7942489dc1e0f1de2f06bf14c7895fc9546412d517098f1266469605e8fc62a9bc}
\pessHexLine{4ec444efcd50fdc1153c9f98e95ab8d5c45b998003e1d01c2d256e61bcf8eaf28d90010221b329482df0e3b15edab9f283772ff69f8e442e736563afee0e0f9e7eb677f0f4e9353867a988bacb4182130a3c5148d6f5778f4f5f9d5f3dbe32b399493578a13783a0ff9cf65acd87ed8a629c57081a6c295dc306ac35b70eb48315b4f33a9b83cfafc0f507b7da2ad21ac2c21bf821b4171335833f49f94cdd79}
\pessHexLine{e1ccca26bc5c2cae2806c067c5f7ca9abd91001beca18881bf357b139c0e41e50488c7fd4028c123de04c495f36e04f24466e025002a70553957423b584b81117159ab620aa14c2e9583b05475bb77f81c8c3419e2bef27202e1e954826f07831b00809efca0b21b6d4d86661187e21c4c99aaafc169d21880f2ebf865e695cdadf21267fe3818985c65a219a0e24467d2aecfe444a5e4720864f03d703d81be}
\pessHexLine{f72657097adb5e002ad3bee159326147995b0520910721ce95d314de98a9395b190cea948f050002239652cc69cf1c60481663f5dd98078d6b62a25b52f910f7301c08f817b1d71e8ae74065d181f8bde0218fc4fe7028229d017c1b6fe1cd21cd063f8f2bf1b8ae88f019f83e7f2085d5f42284064aa605e31b990e05491f8a23922520c00aedcf571ed765dd820e4762b2868132cfc17b419f187c053eab3b}
\pessHexLine{404f442dd664510842a5de18c2750c04ccfb9eacc5420292209735d2eecc7f2ecc12340e9ad1a361ecd6cb255bef25e404f08029424904c0861b552693169c1d220c84ab14a21a42c8af6c061e4c7aa66b32d954cdc2664f404ad8ec0f35dbfcb8dd2ebc03076e09fa9311ce33f55b6dfdfa52cd219c9475c150db5fc3e607084537ee243fde1f853f0e86950b1bc89be0f6a998a5720e9195aa820403498e88}
\pessHexLine{3f2606d660a201040019a01be090bc4cb74d307e2e101d9befde70b9b348cf8a6da2f699d80ac5018c52295058f9b1c406d02178c41511fb9ec9c0496b8197a740580081727aca245a922e3b0a41915b7d835b4148aac9e82394c19ae10bbfce4084880a86e1d033c1d4251795114b5bafc4b2487e1b2fa1482905c539e4d8333543273769307b91250303ed31b9b4921bc48df3764551e18a94818910f46046}
\pessHexLine{a39cd411045d1bdcce4dcc401f0e417d440d83fbb8ead1a34e93d0b82a305260760b30d5cb06248a3293220a811a80f1d58d02aaf883d159a0b91e462fd71b8333e71f02d38750058dc50518d4b6716a900cd9efc5d1268dd502a6e46c7b2bdeb5a48dca85c6c0e8c0a923526e61dd79dd36b4dfeb8ae6cb490d17ed73eba63b0405c7acdc70180351678e0102c79cdb633b17d16c95895bcc5d475f02cef047}
\pessHexLine{c57fc390a7a2886d735a4b2d681606685c174cc31f969b6bf0169c344452294881bdc2813fa70a0a8b315569516e1c57996c7e44232ed90f3fc1d09886429e2bc7f6e4524a881303471f985c8c46f7175f887dca94c533cc8c302159c80ceab42735e1381cde501eade282f709bbc8176ba713908845e14c2eb1140dc50da18e7c8279a2c68a4814850d4ff05d9b06c9efb7043e0322deffe9af64935a71b66d}
\pessHexLine{16b345cec70d1a0c85db4bccfd9af4287d0c3d668cee12e00e84f98c62bbdc6f09fe423ada610279110a5993d19a08470ae7cb0d0238afed3cd8bc15fd4d0fb81f8822d2a306a8c1fd82b061afcf702056b0049d528c451853c3a804884fe02880d209adfd602c7974f1d8ce808a5b3150a83868e44f8747bc17d6ac72dc7fdb65da75c1fbbffc5144274825fffddb66b10bcfe81da7d067dfadf40de5c863e7}
\pessHexLine{4cc2afa28d49f8b8281e3714bbc07a60b3240f9679be6a8cc0a5c24f66bb4d90878cad8854971337e4c566063b90299f5ec6f03f6a62c533cb2a39c478b40f09250885cc02ae810fa22ad514b5733131f09fc68ccf84169eb45907ff158b107fd11e54adb4220a7a5412aa1088f3bef8a4a8e4a012e321a2ca7e9f7409db1f72323faac879db8ae53aad655a9ad440d8b66c98e5f43217541fbecbcded18aaa3}
\pessHexLine{91c03f201aafc3100b661876780da790ce5289dec3a7c29dff2e0e1e72c0dbac215577dd1845dcc299d4546041bc3297055c47862a8f261481ccc3863482f5eaa936838c569404fea2321a276ea4c5163c9d75d28e186d395fb42aa60d236d22d42a9cb6144d948c533d8392149f75573eacfe47b24da81537c920544c8552b5ce12285697480a12f40dd12cf8214ad6ce6665cce1ba904113920259a09baf98}
\pessHexLine{69cbb0ae8cf270746a617daf0ff7fb6f5d4a3f96c3d2ce14f05020b79d67d4a2edd2f7aba2b84527cdf13868d4ca36a32da9603c0f7a5eef0af447f4c252f88633d48fdcc1fd42e5deab6c88a2725be30dec2b8f1e898d5d34e08602a449cc291ef8b71033bd874f9f12e1d473eb4721e6a0f92596583c63a384ea2af45885f661a2afe2ecae087e4d3beaa9024aab6e3d46b669bc0d66278def88e8c3697cc3}
\pessHexLine{a42c86d7dd89c643dbbe62cbd25e6187ff4f462b8b398c9cfe2ec5b5903e6cbc3c6af2c7f27c6c13ba1560c0a887fafea77f624b7124f8e4cda7c0f73ffd8b52008ea586e3179f7fc98188e7ac57dc110f8dc76607caf0f55ca35d39aa0e9aa11193486b75edb039e98fe61d3a52dd71ab4349d72c47b809797f1981e7306c44f6782ada3b589487f381944e6e091e38111dec52d5dbd79981c32a602cac4ae5}
\pessHexLine{9d2cafaee0f90c0eaa0b84ed5b81aed5d3a4fa180daa0736a5ee6d486d09c8553633e9b46e6478e8f25423aafff97738e0761794a1c353975b9fd44d5f5d93d8204b0835ba35607a68dce9d1b59f432304272e5b287cd1d6edb417d6ccad5ceee0b66f33eda55d9f6a9bac40ade3746ea887891b8997782926f856ac6882bd5e4db43f936bb3f271223393519ba3edeea1e5107b136eebcab60aeac936ed9634}
\pessHexLine{1e8605fb8d5ef59764e30eb7c24e37af5d4b0c1383178a788d1368837819a4f4f8f6d82a99eaef77228426b2f16529a97d568f9a366cec9441af5f58469b9e1eb8a5d095f20bd5476fd00fc77cd8ef09d94630d5d6a930d6781b3ac38b57ab961278b6b8d36a722c5f6d5724eb6f4ded5a0c2f81fa30ae16f87090bbfd0ef8a0187a20defff91fbbf9ae5b0342cb97d33b108798c6969b15a5e8803b6fe64226}
\pessHexLine{dfaae939f777ab2d056656771e2f10a7afb65d36346e5cd40db92fb8aee23a7f66cd92af90803ff074585c3a946edf0730893a35ceef0270bf73c695dca2b172a9f8fb0117d80b31b37040e88b633e14909410f3c3e1064fd4b4274f0e200130d23af4cefadd2cb6b06592c06f806e666cb869e1ef520064b56f2fb093029c9c5fe98b0a5b335caab2391c9778919d81ec40810563251050fc15b693ca76d6a7}
\pessHexLine{bf819f78cf9da4660efe5ceb3ad53a73070f4e74f56eff51c7b127a8539514d2b9151807dbc36519d238806e1e61295c026060643e45f1dd40870e1bc5711dea22763fa054dea958fee8671c1449fb5c5877526cb5f3b2abe1590fb995ac64571749676cb6c3faa5584bb3d2d58eead7e2b4f596c144241d5ba6fb7e6d862f7b3b79cd7bb0ba68337b9ed18bb2b1834773c49a7c7e1b9e85ee749f50f905cf6e}
\pessHexLine{1eed7b6e1eeb8a14978f6dfcae4b11e1260b46d18ffbbe75f43f504b030414000000080000002100c45b526dd3060000f816000042000000757073747265616d2f5175616e74756d416c672f5072696d6974697665732f4d41552f4164646974696f6e2f4769646e65792f436f6d70617269736f6e2e6c65616ecd58db6edb46107de7574cd1170ab1e84b803655ea028aeba4061cdbb11d3468900a2b72286d}
\pessHexLine{b3e432bb4b594a90f7f63f0af413fade4fc997747697a4a89b6f0d90fac192c8d99d9933672ebbdbdde0401633c547630361dc81bd9dbd6fe04599e031b22282be10e05e6a50a8514d3089827314c8342650e6092ae8172c1e23ec453b20788cb946601a12d4b1e24392e239187a9f7281707c74707872711805fdd28ca5d2bd46175c22cb82ee7610643229050601cf0aa90c3032e145c97253667d318ace14}
\pessHexLine{cfb8e113d4d1f3fecba89f24f44be6d1339ee4388b0e645630c5353de92b6ec6191a1e07c176f7abe06be8c7a6640262996b431bd2975a18ae4816cc9504a686dc28a666409f3a082ec9f45ce6ef5149182a96c763c029c6a5410d2ca7ef060985047e3abf0099a61acd16300b96918ae72310f2aa7b2555122c08e409c81ce115fd77e010a089954e051b4570c627d28053d9e8e209e6869b59441671faa9dd}
\pessHexLine{3a56b9bfed1562db25e7a62a63fb1e5e3fdbfd760b0a56a08a0c4e7b0f1fed741f3efaeecd56506aabd86ea691963283620685929305a7740487132454785e94c63930940419cf493f614a600513264a8b8a33838469039cb2d888d963b7ff1805a9b7a657d6261e09c70e72dcbe994a1518391a095a4cb68c49de8c0967a67599d1332381626769e1018a1c657296a1261a629b296be8419232b71095860d85}
\pessHexLine{f5d8a11390e98abb271f309f7025f38cd0861e9c2a160b7c2e1314116605c17f941b548542c3ecca8f41200bcce1907625163ce1267a46085e14e848d7ad296781ac99d0b080823ea9b16f1380f2cac892722a8980bc4b30b56b4fddaa3325478a65105ef184e0efc109331dcadc9ad23d784af916eec1afe0243a1de805407f2f2950c4ea03aee2921b4aec9174f961cd8d32eb20780f9d3440f8a2a4981eb3}
\pessHexLine{992c4d1433c28dc7e44888d6536ba9df3eaa3e8cac9087de7eb0ac2d92f941bdc3139ed38b8b324df91476212464e835fec89599d5ce79df6a9f3a412030cb188c5c0c8f6b28060a99e0ef8971ff118ce8bcd968c93b0857805fb20d5a7ca9916bd69c96c626cb5cd861136ed04e302c80130a4cc9877df04f8fd910c561655f349452749c4287e058e9d30ac4392c4ba67622fa3a5217060b08d3328701ecff}
\pessHexLine{002aa57d1c556903609eaeaf6044b4a88b53aba690dd23340d2d2d5b9f0a5eac67e597205e515b121180d63c4ac926f877dbba366b817d4f2b8f3791efaefc5a46b07adeae42b548c526cfa1b9fa7bf9e4805e07514bf14d7cf985ca6f1727d6c40463615b87ed3432752d1ba75c1bab5fcfb4c14c6ff9169bcba6679195579c7a85548e6d0da9ea4ef7ff21d552386b036f527b5fa58b8c3baab47d2ec62dc3}
\pessHexLine{bb86713c59eb7753a8ea2dfa3722bfaafe6e746d575747bacbb1c2a64cb166c283a190f15b22d910533b06d9b2f57ece4f5bc1041aec0aa7b8cdd7867685d46eae9c4f904b042cdc54f60569188634e2bcc5645d430aeb41f4046d32257e846c194ee55fe3bb60b1412dede1047fb623cac242b77253a9aac61ccaf8941b52ec175124781e8bd239e506d966d02b493466e40911680b4aed83a56982f3d322bd}
\pessHexLine{548ad3985a0726de1490badfd781596cf6f00076bfd0f4c3538f42441331ecc38ef53087b58947d2280883cdec6b85c2eeb7581cce5696ad9489366d7df8c7b5327aba03df5761b6cf2b51fff9e98f3f613e3addb9cedccaa3b5f3d33ce055cbab44ab24082bd75bb9b03cf3dc251b68cb8d83e52df22268edb03a1c546d75de491755b6c256c335a06e59e8b62298c7cb47a8ca397f1efb4d722a7043a6e9f0}
\pessHexLine{24ec8808633a7d57e7aee5f18db9e38e6fc5b60e2a14cc6d5cd022df81dbecba8655f7cebdeb28137f26aad83cb17481a1cde7e16c1093771ac6ae10f516739304fef91bd415bc5ed14e35cce000df0ddc20ee56bf718a7d9d0a37f5e7aa28cca7273b3cd10c4e13350d50c3bac6c474ae1d61fd0236bbe245aa559a93184de614dcd7de24f027f8554a39773d826e07e2eb2ccb6ee3b0bf0f5af1f8e69ab354}
\pessHexLine{ac201cce406694849d3a62f460cc6ce9d9afc4b83e368f6ba1aac763d3b1dbece5f6e89dda537e75fbe14f23e00ed5b6bf70a3d7dce15c47ebf99677e7f5fa664091ac45f7e0d3ef7fddafa1f8a1f92899c27eb501c0310dd491729c091b15739a2f84a85d1be73edeb238baf49987c26f4c2b0a576a98d0928e59fe36902a4dab0ac552f98a525fa8d90b327f3342a52645453f6e55650676f5a059021fce9b}
\pessHexLine{af3db89c15f8d14740b51eaf392543b3acf339ebd6baf3389d3b93d58ad6d8d7d0bf1a4029681b08b181550f5a00564da5de72e5aec5db77460bf87479d94d45766d955da85fe14d852adaddaabeec753ad71f24966c0d7ddd217096800b37f7a3b6f141402c75ff6eba07fc17504b03041400000008000000210071cf8d1d93070000181700004d000000757073747265616d2f5175616e74756d416c672f50}
\pessHexLine{72696d6974697665732f4d41552f4164646974696f6e2f4769646e65792f436f6d70617269736f6e2f41726974686d657469632e6c65616eb558db8edb46127de75794b1588082457a66026cb2934c00d99964034c1cc771b00b1863a245b6a44e4836dd6c6aac04f9807c855ff6210becfbbee753fc25a9aa6ede246a66bc418cb1a4665fea76ea54351f45c1135ded8c5a6f2c84e90cce4ecefe06df3499bc}
\pessHexLine{92a28a6191e7c0933518594bb395591c3c97b914b5cca02933696051897423e12c3e815ca5b2ac25881a3259a7462d71952ac1e2fc4ae512aebe7c72f9f4dbcb38583476a34d7ddec98217521441f428080a9d35b90c025554da5810a8c2378d286d532cf275fccca84259b59575fcd5e2bb78916538d265fc85ca4ab98bafc44e3736081e450f82bfc0c228bb29a45529e8156b616f7494296377d152594875}
\pessHexLine{595b3c1a7f149530aad665102c4a906fac44dbb27e81f072d00da936590d0a5da2b7d2ac727d43260afc3378a61166071b745980037420e07c74835b5083552d2d6941a7d456e307eba4d1c3aa14395861d612377d59e2c156956b9a0ee830f0dad273b7696da4b0d244da44f275839b536150b2d5202097751dd90daa34b0ebe517a71fcea1129534b1956fce3ff8e824fae0a3bf5fc7f0028fab74cd5e8d2a}
\pessHexLine{b5d51636bb4aa3945aa1a1f857a2245650b346a52e7f9446c3d28832dd7cccfa54cd12a33f10084d8df6a94c9656d91dacb40177366d8d39d2a528648de891c3004f44352089747263c5125154cb946629ca91d39e0f46d409560091165955c8def76d1ce7684b9a3719f956c0aac9f32815a80169c887c4808a6572e546ffa4bde18dcaecc6cb3887a7c2cef0eb738c797806af8067f1c94500f0eeedaf6ed9}
\pessHexLine{5fa19b9ad38e18419de41612086984284c2a7d83ff6bbfffdddbfff4e638b06d252a8b01c77c42f0a2b6ca5a84a413e093ca2106c8c64ef352ae1119d9335ef77ecaf7cf20727b667fc0944bce22d6b36e9698192963bacba91b4c4eb48ba1d4827c0e2545b2a4b4d729d981a662dc3bebdad47cfa1e5686a7f0d02be76dad8cce2e5f376a0b61814fe0740661493fbc43c293f9d88f0301b33e500a35a9481d}
\pessHexLine{b406b186e938cc74c128c59c73d449b62f3599dcf1047ed79d6578c0d7bcf1ebc6a2c5f09393c9e6fc8ce4dcbaed207c33340820c4592b71f6b95cab1a13b6eea2bbffc8f9c06d884fe7f08fe7dfc6ba949f112f7ae19d34b7e8cc1bed9889433ac8748f425de6bbce9a552ed69fe7aa9a36e6bd757dd0293b5688a220dfa0a787faa0f28c369fec4843bdcb5589a9855446fa21ce32d8c81c2911b6226f641f}
\pessHexLine{8cfeb469034650fbbf5d0faf5e61a14c9124db4767f1698caac0271e6b437b2ba3b62427974521d0dbf2b1b2097245e2a83f6493dcef7378ac758ef2191a145f5ce7d8ec6408a0530f1e06905ab545844a146d42ff195920baddd6c758a5ccee4a2c657e897c4c2c1a2f514e2c6924d9a7fd79003247eebad726b8f0dbee5aed8c44b7b1a694cdb0dce1de5450b5e1c94f3efed40f9d3534c632edf0b260ba89}
\pessHexLine{886eb80398acf45cf1b8d4515232bb3254de60b1b57abdce7de16e498b51e3a2b2e682f54ca43fc8cc65734202135e1a0e3034fb4319cdf3d5408a4769781f626be522193a09adf3a760d9578477bffc1bc6207dd81d45c3d9bc87d21071fb5432486284751f42515539a298acc2a83b239cd688c3efa9e46f252e3337f0f2d0f239f086980f49ea5d5124fcf31a77d4d8493239c1cb3e3cad08b76c8a03af3b}
\pessHexLine{9d9ea15363440a3ef8ed7f9e6ed8c48da917ceca642372ec49bdab4e7b5b3bf35b1fdf85701f83d961a6ce62a4b0b2eebd8c47afcdc2ac312b9ad2a1f1e2d3bb6adb203f43da3287db8385110a0fb8a6054ac25045a77409f6c235d96d1f961df6609497652a730c09482c27bb41851f251111a08b719df82d53853edcb443f74d38ed53c965124b98c8b32982ec3bbf61d11f633a3cda1c38637a42f3924718}
\pessHexLine{472d3c9c526cd2d79865a1d3d067d51d6dd868000f1d17ecb79d7b3b2ea013c06c99a7bc2dc189b1e829d90ffd8fb1e0d626fa3748b1b64524b0e0b7eb19fd60fc40d4b54eafa7f538622ccb640aa043b0abf4986470381cf407f6e7b96d7b4ab63af1fdb66f6de5eb44afa8c175db557d8547fadad1de92c6bdf89a6ea35c101c35e06585e1410b878daf91dc099696a70ef03eec6813d2fa08d85b1dcee1a4}
\pessHexLine{6b133c8e8fc392dd700107c1dd43e6be1370622348d6054c36fb38af0b9439b8bba4966ea36d5d8dd0cb8f8802e89bca73f42f6cc6ba5bf9e81edcd559df92b1377d4b3974d493ae374b5a6724581eab7aca63ce2f47bc763b75dc5980c73d6ecfcbfb9dfc114a1932f1542d9fbcea8cb886f59bf56473d0b53ab3bc193ed2943d5347cf6f6d5eae076cf5e0ce46a1a585bd76e1767cceba0e22bc07214f371b}
\pessHexLine{b710735fd1c6fdc70524de2bc7ebce10570e334ed523993b5eeea177ac9fb8bf570ffd7948d6b3011cee7fcd70de5cee12d7386f72ca89c9a5bc10b5665ad8b4b78ddffefbde8a7a5276f47150459cbac4432b41b70827690efd736b1a498acef9aa13636fee960ec6b4e47a5ae13f4d5da7d681b6de8a91bab4f440fb0ed6fcbc444095aea60d9bac851dbc4b9b337916023ff143a5f42e90794020b5f2ebbb}
\pessHexLine{e13b38d771b16db7112bbf94d9bbafdcc18607e473d25e2ff609c881cc3de49740efdefe4a5c3a773577ee0b00bd481a79795f822bdae4a3dc3155e7f17d24f018cb38921e7fdcf5c2f177504b0304140000000800000021007c273ed7e90600001217000048000000757073747265616d2f5175616e74756d416c672f5072696d6974697665732f4d41552f4164646974696f6e2f4769646e65792f436f6d70}
\pessHexLine{617269736f6e2f47617465732e6c65616ea5585b6e1b3714fd9f55dca23f23449ad80ed0a66a5dc0719d3480123b4e8a14305c819aa124229ce184e4c85677d07d740ffdef52ba925e3ee6a9d12b4910c3a1c87bc973ce3dbcd4d3517029f2b5648ba586301ec0d9c9d977f0ae48e884923c820bcec17ea8405245e58a2651704b39258a26506409957091937849e12c3a01ce629a290a444142552cd90c67b1}
\pessHexLine{0c347e3e679cc2e4f5e5d5dbf757517051e8a5906a5ce5820f94a4c1e86910a42229380d0296e6426a20b8857705c974915ef045742359ca345b5115bdb9f82dba4812fc9fc8a2572cc9e83aba14694e245338724b9528644cd591917ebd7d1f5d67f41726f53a7a453406089e8ebe09be8509d354120e0b33087321edc1f483182566f268c634c4d50682e0ea3117888699441f3545b41210f3b9a27a68e0d4}
\pessHexLine{42b26c015c3cf85120598238659862cec9027e3740925817840719315b45309596456c36aa22b821f1271342524df013c8976bc5625c8e79ed61d4d0c6ccd94a68f8934a0114cfac02bba534d76ba44c69b87b75fafd107292531969fa387ef6fc64f4ecf90ff791252423295548326da2d7033ece1499397fa1c90cc956d4ee3308444e33b8c28f108017889101f57d4e6378816795eb0999516e3fc6b30441}
\pessHexLine{2ed90a27a082e6b8a5f8134d6e38264f6986127d60895ec218de123d807100f8e765c1796386a14f78facaa0109ec213b06b0703086939ec46607c1e74c244627ef51961ff68d34df16f983bac7198adca85e5a09be606ed9ec28545c4f3f31a997f9cdaacb49c85921ac1874d65b41886c2cbc7ca01c5607e5f623dc2839009a0de2240866aa4ae6d0c2bda0e56618cf134d287032fb124c333f8a3054b09e7}
\pessHexLine{c40822ac28ea82e5d16ac1ecf3d5c1a04c3688522cedb04ba39b15e566c02c7668946acebdd5285f395801154a237b702c30bd4ca966b1290fa3400303a7694aa046be05c754699a1f8d892313e7a01ec7704b17080e95aa128efddc4476a86d92e0f25570800b75dea2ebbad05832d5243f677c0eb335c6970f70b71177d8916b85a43be73dae53e87a2032be86bbf65c3361d8adaca13d89217529d57593d7}
\pessHexLine{2aa09cf39a27ebeb0da13a07b284a1ab2dac876134e03459a0a9eca787ae70179742e92fd56d69f73742702c5f47c87e469c406d7688ac2562c4731bb1a3f21b291692a45b745eefbf24ae41400f7f667f26f714ff193633a763639f53ace7ad043ba00c1fae307a296b80d9b359c7e2adbd809cbd682217683db6b61eb0b4da3ce205e5cace10dabe80bcf9e08c239da73293aff39c5e32cb38512e45726b5b}
\pessHexLine{9b198aa2e1b9d8bfd8f0d65619da6ca645814d0c5aeaba3eaebba249afbf4c5a273ed85cfc798eb4950ebcdb3ca59ab6db509c6ec232fcb48dd20128bb7883484b92297714fc6c212f245eb4f32203e1f29fffeccf189d0efd983fbae7b2d76a3ad95cb2e86cd0a4af64e86b2ca8c3e051fed3566fbff3ec26ed78dbe906d8341c4f6cc545cfbe1c5bc676ecf2e3b91f3469df4663bdb5ce6a4761d946d7ad32}
\pessHexLine{ccb8883fd52d35f691b659757deb0c13c6cbbad3b1bded8ad6ad7ecb75dc9ab2433cd45ab6dd1361d978bca5a6eb4f6e6cf446a6013c7962c1e8e53bb4733e3a5fadd7984570173d62b9a0039996d8ede6bea1710f5279da913b9785d24b1e1e851c69b15870df2ab92e312b9d0b47670273e23f7ca6cd19e589dabc89fbd16c395a1352a7a072573878023f95488473a611231c742bfefbeb6fa8cbe5983e6a}
\pessHexLine{0bc52ddc4bdbab65e47dcf256f9b5ef332ee0f3eacf24f498e0f96c4b544bbdac9e1f6cba0bea0dd943ad9b4cc6fe7b5ce54910d1e487b865a13e6a49c6adaac9c8605dab7dc1047625e58891b4d983af2da61099625c3375fa7a0e2fe422a0db064bfed7ed8569c1e797fb3b93b66b4425d9fa370707f19dcdd03e5f8cc398073b3b0f970ca398b5b4f6ef79a5d92e6cb015ffd2396b9fbb09ab7e5d5b0ab08}
\pessHexLine{0e81e3c87b3dfe72795b0cdb129fada7315118c65ae7b88d357efeef3ff62d117765cf4c53f979cae9dc7d4530b43fefed5efd95b2a1619bc26dd737036a9da6fb93b82f9abaf10f70a28e0a20c4464da4e8c9554381034bb2b270b8694c4df48f7e52b392ae5654aec17f9f92165c33a7a335a4446313e8c443b8c426710d0995382f698a47fa7bd55c57b89eec95d1d6dee280d2ea6f2e762967776b51af6c}
\pessHexLine{37167eed6657d14be78620aa75f6e98980ea299b2b2f087c38da5f0e31e1ea5de44db80f809641c3fe27e5704fcbe7b458bd6fbdb908d5a6dd7a8b42d928bc4a9d481876066627066aec844633fbb5e84c1459b257149c660bbd9cdac95fa08bdd1270c1ed055ccfbb32e77d61f3f9749e625b378aa4b678aaf6f18d290d042b8a09b62fe13e6937f3b72fdc1e06878de8824e4d064fbd870515700f44db5d79}
\pessHexLine{119a5f775cabaea18df178da83dad85110204bf6c7beef30ff07504b03041400000008000000210064f368e835060000341700004c000000757073747265616d2f5175616e74756d416c672f5072696d6974697665732f4d41552f4164646974696f6e2f4769646e65792f436f6d70617269736f6e2f5265736f75726365732e6c65616ec5585d6e1b37107edf534cd1874a8db4b11da04d5ca480a238690027}
\pessHexLine{71e2040d60b802b53b928872c90dc9b5ad1ea0405f7b86dea1ef3d4a4ed221b9bb5a492b4b76e3f4c53fbbe4cc3733df7c1ceefd7e3454f95cf3e9cc4227e9c2c1dec177f0a648f118591ec34008f02f0d6834a82f308da3b72890194ca190296a18e42c99211cc47b207882d2203003299a44f331ade2122cbd9f708170fc6278f4eaf4288e06859d296d0e6b5ff00e5916f5ef4751a6d2426014f12c57da02}
\pessHexLine{23086f0a266d910dc4343ed13ce3965fa0895f0edec78334a5ff948c9ff354e23c1eaa2c679a1b25a3e87effabe86b1824b66002f0022519932950189c897e8ab99db9a854a11334a0269028692c79a23f1656de1176a9e46fa8553fe717ca8665ba489c5fc02b4c0aebf64ba47f2c524e52f8e9ed29199c18b43df72212eab27fa9f4f20b07c6edfaf00304c3cec7c2204f0931b7f31886aa905401a631a284}
\pessHexLine{53ec294cb4ca28ad8a929d6b35d52c333d82697daa4348dfd00e33cf72ab2c4f008de519b3189d3ddfffbe0739cb51c716af0e1f3cdceb3f78f8e83c06172927f8b98b81b280573915945b28725a0c63429152c20a43e0c84d448e2fca58859a52beec2c739ee4050a95a38f8fcb445085fd0640023307cbf4142db874c4bee09265688844d8ac734b7169a592ae348565632293415f0257e83ebc68000f786b}
\pessHexLine{1c13a5bd7b2634b2740e0ddca1144b158d8130a5b860c36bbfe6c8f1e7894f41e792a7449d4378c56c37fc82c3c7114078fe2d741e3ca29ff4384e28317050beb807fbdd75b021ad0ee312831aeca1ec5e2e9126b49324567f68a0ad28bb0bd2cdb1ed134cbfab4b7f6c5c5607144502b38cc1d457e8585d86a523df6e4365ec0a864edd6387f08c94a17300bf94fe08202103e888caca496076e9addad98d17}
\pessHexLine{c61ffb1db4878a1953aa9e726de7dbb7f91cbc979ca8381f729d14dcd2ee21237ef1848927945b3d3f2d26137ed588643fdad5d5a6ac04cdd93d23c12133864f25bd7e5b8a55ec2b019df863e81792e9a9f2edf79c3a3c26014501b1efb62e7cfafdcfb2fc3b67978982eca4decb530fb98470c3746fb473b3fcaf9bd92f0dddb220cf049b3e133cdfc8d232559372dd92d125fad52539514ac486cba940ab64}
\pessHexLine{95a6784ac0a17cfea618737bcb2a7643ca8e48fe481c9e50badc9ad31c93b894ff662cf155c04eeb9699e4211cb3b92a489aaa6c43079d59c2580558f67ff0bd21756d54de96b6f54276268584113cfe91a491b2b94f61c278ee046ac6e414a1734dc49f39ce568055215760d26343e3099cad70b8c5c279507c77b6e2154b2c084ca7743a69b48ccb702eda4b052c8c29e5811416995aeddd2910145f3237fc}
\pessHexLine{94c2dfaccc62f2d92cbe61cc58d5197f30d5d55b1c24cbbde4f7b6692f9f847731054fc9d9738025fd4261b05cb2a1499b874da73af95ea16b9af4c4436db876e6bb4dfff76ae3d76a4008fa67377ced6a0dae6febda695b7bafac815bb77be883f17c94303770cdfc7078b89c6a5af0cfdf818a4a8a399cad15af07dce2083f8e044e6c30d2ab27cb6a4d897985ccd5aa059dce83bf192302ce6860fb95e614}
\pessHexLine{02da09043cf10fca936e3157fba4577db4539197daad1b876377a720c33da68c3257c65f14866bcbdbe33564a00eb55705d8db3cda5476361d2a65eb1f13385ddf4012a653d7c894d85e391d3b45b2cbb3378569e89695508ea071f3186b2693d9d6d61f25eec27097cd1fbb30fe6f0508203eab0c94261b0791be84b3cd02eb3ac2d02dc98ef8c484eed013b1d6962f0b613971c79b1fb19458d5ae303d585e}
\pessHexLine{aad15dc1281bf531c24d63d407fa2f5c670fa9054c75881444ec7e5a68e66fa8e1a446921d61fcaa92888e23d751c9ef1b554d61ee844edb26824a376ec6cbedb50b1de2aa17c4acd23a8aa7b3a28e37185ff69ce750ff5d74dbc15b53e7f35aedd80d34fd1c0ac7a145206b1e1ad2185c7c61153ff8422ade52a611297bb57aa3aa7bb6f75aa7dc9efb5410cfb4795d2acb6a6b34663cd6fcda14643843b4a6}
\pessHexLine{4de0ad83d9fae96447851f8d5b6ef977a0f39ffef8abfdfb42e9f806edf61ffb228cd0eecb8a7b46af61b42bd3eb2f2b0477b59e2d395d1c4c37627dc3a1fb6ab393afad0794375ac88912697b1d367da7f11b554680a3eb55feee88b44534895a657e6f4bb0b55eac58b243e734b0461115d7ffd8f615f25f504b030414000000080000002100235cc86dc90600005214000042000000757073747265616d2f}
\pessHexLine{5175616e74756d416c672f5072696d6974697665732f4d41552f4164646974696f6e2f4769646e65792f436f6d706c656d656e742e6c65616ea558cd6edb4610bef329a6e84502a44dec430cb87001c7b55303ce9f9d20010c8558912b715b6a97592ef5d3a2f7f60d7a4b8fed6bf9493ab34b52a444c94a6b40b6b83b3b3bf3cdcf37f4936170a1b39591d3c4422feac3f1d3e367f0b688c58de01983f33405}
\pessHexLine{b7998311b9307311b3e056a482e7228642c5c2c079c6a344c0317b0aa98c84ca05f01c629147468e514a2ab0b83f91a9809beb8bcb5777972c382f6ca24d7e5adf05ef049f05c3274130d371918a2090b34c1b0b1c4d785b70658bd9793a656f8c9c492be722672fcfdfb3f338c627add88fb777ec42cfb254cc84b241f064f84df02ddc482b0c4fc172331576b8d02686a896828936ceb6b11c4e529905c1bb}
\pessHexLine{f503e4c5d81a1ea1eb123f999c6b3446c574403594e44e83bf00e882e0fec5d1c900329e09c3ac589e1e9f3c1b1e9f9c8c18bc4b640ede3fc88c9e4b44c91d4fb94543619ceae867424f2cf1e27415688560c631624f787f0454595d35967680d84669114b35755ac42cb32b6703836b0b092a521a1291e2b1c088a9ccf112b282a2a1109a2616e41a398a7a17126388b6292b511f3702f2047fc7b0903609e8}
\pessHexLine{26441bd7f16926ac8c9c1a345559e622a8f84ce49815a219b856b45ec85889154a6a45670bcbc708492e22da0d8239ea762bbf0a3597462b67e129bcc678a4e2a58e45ca9cb3ec5aa14b991196d3c9df824067189de75271b3bae163915ee2050490df704f227e2e2d7bc1adb8cb4414049991737cc0949d34004119e82d646c13bcf815b77de82134f8fd0a13daadf7e13400fc592b851ee27a5d0157099da1}
\pessHexLine{54639de4bcdede0769c4b90f2f4ba5b5a9b854b1e48ad62910fd5dc67da0446e5b77da74ceef7718531e21931ebefcddf6d6ed3d7cf9a77d29d6df6b8569ba791bc1d03b864f2d375167bd0443381ac07885793817b84d07995de830d30bfce45eea3bd03331e5ad6bd1a4196f8722a4947f241c2e183da9309db6edab82d5ebf0d941cde8067ff8ccff65739e6201e74e1045e899fc18af5053947035151d82}
\pessHexLine{ada0e2a96b6c92cb0342dd77eacf2044e56601f75d6ac2cd93a3fda0c532ff494bb5855c2a26d6f7f50e0013ec39a7e0441efef8cb8bed458f44fb6c418ed0814e19afc50b5510a26106db137e731992cc6927d26a6acecd94cc7288246bb0ebb4c20f5d5a22d65c76f7b8758e0d708e677996a598834ad4df49b3585a7c76a9b7096199f0611dd0839a40afaa13bfda993b67604db1f63f478683fbf2dcc049}
\pessHexLine{c9fcc68e88bc86ae4ba76dfad20aadff0839d22d5108b57f6200836c4c14e09363285c76903ac02e400d1f7b72bb7d50efdbaee81be407e875b4c8ae4e52163c9d617a72a56052f83b1bd8c0d9f7c096bb4bce3b4aac4db301f10aba92363c7484a30b2227e0c552a612db3aac996ccbb137464f0d9f6dbae622f41e190f8f5f48131568067292760c465eb219710a785271d218d1b7051a79c35768008b3852}
\pessHexLine{958cd0ba32be5697dce671c8fcc51ec27d07cb3b9aa0f8689425b8b39e9d54283e874b6d2eb4ca2ddfaa6bef67a762382bbdda2009d6d05666c506cb94666fe4779dc4be74c734399c629e7427c101c5d1af2d241d219d6a158b5bc7aa2579f7e846a4ad62ad93abaa2f5733f78f793dd8c2252ab7513bb65e9c6b51c6b939aa2b7703e8c1063f0fe0aa506ea061b41162a66269fbb04eddfcb39e5743cce76c}
\pessHexLine{b3d33cc26474c4e75b772ad56446a3f146504bd525b64437fb136db46ec27ba0bc734e1c963f957161dd96693cb8924b117f200946632c59a1275570f1a9660d1f619f7ce4c72356d1f810fa2ebac963fb8cac72cde5b5c606658848283777f0ac0fa097a43a40e9d2d53580fb2790b0ac83de2183caa74f87951671e1569ccba96a001d4b1b6535aa3450e2f3b2a628ad12935fb490ac4e0ce0b9d6298521a4}
\pessHexLine{321e41e1282ad95900d4f9e52fdbacd4d1bad96d2ddb31e1f6b6d9a031dd60df68bc517454465513859ae834dea696a0ea3c95c15482a19b5a7cfa1fd0fc3753b055b5bdeede50ee36acf7ec7939174889624eeee0cb251165640b62d101d0db23bde20a7c416fbc363adedc1106a7e842e7ddd4b2135bb63e7706b722d78589c41bca003d21802a4a75e38211598aa0d872a02bf770b73ac82e491b9b9248cf}
\pessHexLine{333386857d2e0977377323c09466a97041e8f77774b8d2f64193b5d79ebb5e47f184a3aac5284eff71f8b873f883320015b7ef1b7ad644871e7b1f9b46d71ae9a70d088a1f008173da4cd2eebe3ef013db8c67214d6d8dbebe9ee47a2d671e7effb39eed1e99e7fa8dd7973cd18bffa5a94a193f0eb4078afd00fe37d8fa7be78c2a03707554b7801ab2d04d0ba579e1ce1e178b8cdefabfb2b0785aa0b5b1f3}
\pessHexLine{e507afa11e918efaf5fbcf57a5fa96ceb050deb3ced106e7167cab70bf1efb97cebf504b030414000000080000002100471d78a087090000f32300003e000000757073747265616d2f5175616e74756d416c672f5072696d6974697665732f4d41552f4164646974696f6e2f4769646e65792f4c61796f75742e6c65616ecd5a4f73dbc615bfe353bc4e0f256209b294992655aaccc88ae36846b66c59690e19}
\pessHexLine{97b30496e44e402cb20b9062333965a6d35e7b688f3e36fd04edb9fd26fa247d6f77012c4080a264b7631d6c1258bc7deff77eefdf8207fbc199ccd74acce6058ce2108e1e1ffd1a5e9509bfe02c8fe0344dc1dcd4a0b8e66ac99328b8e229679a2750660957709ab378cee1287a0ca98879a639300d09d7b112135c253228f0fe54a41c2ececf9ebe78fd340a4ecb622e953eaef7826bce16c1fe41102c6452}
\pessHexLine{a63c08c42297aa00862abc2a5956948bd37416bd5462210ab1e43a7a7efa75749a24f84d66d15757afa3cb8c7f2154b18eaeb896a58ab91e107226158f9ea00dd1d79928985a9f091597a2889e880cbf45df88a49857cf3e67c53c1593e89ac58588a32b91cd82e060ff17c12fe1f59c29b41025cc386e92e1c79504a626a2502807f07f0d53a920174b59ec4f5391e35d51cc171c4505c1b5c145e9825682d0}
\pessHexLine{06a8582e725ca465d6128c7752d65e8936c3442a25573c09f07a0428502858b2b4e41a328eba65121d8010b154fc8119a41069320cb748d7782f4ecb044d723e425d481279902e3805565225bfd2b090b8bf16b34c4c458c601a5d105ab9d2a823203e254b81df141c899104ccf9060a89177389c4904baea6b81ebe7d76f8c91ee42ce72a2af8cdf1c79f3edefff8d3dfbc89e0258bbf237de239cb666885cc}
\pessHexLine{d2758080f00c15d278c1f169c234c290b2094f3f03d423e3882bd21177456d60251447e3f17b9ea782d3a5192b78642896b105d7485bee93a245a76722c9f81a57ca8cfc51166c82f4d53ca6bb41b044f4cc951f78b6144a660b540f8ee152b138e5cf65c2d30851462a9e670557b9e28501ffc7209039cfc0f2ec82947f8a1b248e53fb709a79f499a66cb6d7f5c39ea183ccb8b770ce5304120c05d03e3699}
\pessHexLine{28be842b3e131a77d7305a11a151bf17ac08e1f8049e4899c27ffe06a32f11cdd111fc1ecc8a90aed1bdd06a43fce437e8570ce738355c2797a316b81ba2ef14f495b3aa1835123e05eeacebaad087008c1a8d9d3ac7270140ae24ee4b1a8f28caa58bf2fa31bbb6d118b393b9be1148b556a4f71334a4ab9411c913738bb7c537aa5cf069412beed4c8acc095ceb3981d8b22e5fb181c02a3c50039edf1ee14}
\pessHexLine{01b0e1eeec206d6bd569d1a6ea2392760ce4cd4adddd8cb9a2e4be9b35ad9bdf3835ac16b8bb873f7252a4f420299552606002408b295d5539a1b6c7f2e5c1ce78a8feb5eea877ca170bcc0e26e2bfb4cc18933f3a106b0c618edf36498aba008c2a52d9ab1149b08f9cd8ffa3438a3c4c7fed1d1d927d3b6e38f54e1d561b6ee9d1e3283a8cb04460ded5163a4c1bf8dd824a20cd95be6cfbd968570bade4b4}
\pessHexLine{0df9aaf2e443c06b683008df5174540348543b37a58bdbc285d85735abaa3f55d59a234548eb3da02c8cc5d0153b8d45a09bae725b7c9e7e5f8ae506213bbac3ed9f7f02bfedf0f2ed213c6a5175642446c4d853ad656c137037fb8636f7467abd5844184599b6e0340f9fc96ca6cc45bcdcbd8ee53bbb5e497b9564544f2a3eedd92c0cbd3d8c4092e44c5f10d487e8b88c3e544f543b7b628dc69d207ae9a1}
\pessHexLine{38a6fabbbe271d5a6eb04f3a2e04bba98ab1837a45266df02afcf61afe87cde7235310276b94ac62460d86dd6a25c8c56f7fb6354e64d80354d5edf6ed3f70b55d6c98f7dbcf3e6f7879ed7390725ecc9412d499b8362e2f27d8289b270f88a307ae7c57ebe66cc91b861a830c41732596a49985da61645ad52e552d6d7a93a147cd30b24f9d6ce45777a3c2c5b6622d563f82437c8e2eb8adf102d1432ef88c}
\pessHexLine{0de0607a356a1b4c4b81a4201b258e17d80aa49b7098e5c6f01e6e9da3d49bb1f3effdc8d569f9d18dc5ab12f38341d2c8457af9e0ba3a5187c90ec0568a0d111943bda672177b9fb40d35b1651e0aae3778df4619867884907b2edb0c0362bc49f78f9c0294120ee123875b551dd0983a57d0cd9e7832622a43465bb7aa3769ed11b674f088b46d437c42e36466e602f83697ab31f614384ae007f40961a19a}
\pessHexLine{6eda4e24443e399d6a2c29d20e0f851b81d6ed6ab167a39e563812e2d45be0b098b42a044f2e8db4974ace145b74f917cb0c15ceaada6d72aecf8e7e22e2ac3d9366367c46c62e6886003b44544c3134bd606b59126d7134c1292c1d085e4ceed20d37b604f5d0feac92d1f07f98fa2dd6d7967b29a1323bacca73c2738236b39d2d8d876618a49a4383350dce7325cbd9dc956d9a33a682a74995db7a41bf2c}
\pessHexLine{0b4cc5f08387f98f3b606e6d184e0d1bd5ddd6edcd000e5d69f5e1703ad54a6c89fb2637e6290ea0493535d7c3f29c3509928e0faced54db45c1f73d247b536385d258719af8b97e3fe48cae6a71dd567cd4171176cf9a11e04dc97505dff469b37e85933cafd29a4bf3c9f83b0ce02a210296e442490babf99e52c7688e7dcea958d3ca17522d8cdec9ef7072972a420975f734104d3b56cd303207104db3f5}
\pessHexLine{9eeb4358db242d3868cec328d701e7b216f7a1a3630d774898a668ae4ad3e48d3a538ac7f6d679cc894fbcba7bedcb59d106d37c9e0ee36ad432cde1191dce1dc366fa84dbbffeab45cc931a8c2d1ed8ea85818c3f84b995b5adcf08432fb00012afc27a9abf71b76daa1eed5651c6be4dff87c6aa3bd580c9793375aa50d414f9234c8b77f2f95de8bf33fe76a7306ccb1c6e63db75a266970d835de8e542fb}
\pessHexLine{c3e2d7b6445ffbec0ef6d9c7f61c147b3dfdc007434d1fde07b6081f3c856b4f557fe430e63c661fb6e99444b819054a4d6d3974feee88868df564d1504fd6b3f85d9c608d46b06227784c93f20edd8e35be714d4ff73340b86ea970a747f6afa1c0bb2a113615cb078eecebd76988d45bc7806d1a741ab55afe8e71db91bc1dd4f01e3ab7f4da74db30421bcd9517233627b523d8bca2a3081e1067eefb6137}
\pessHexLine{d273b9fa5fa07fd28d65df90c9ba15dbde737bd0979a5d989b462df4401b7720f185f6247327a5a97ccdd4442f75b099a5a60b87b529bdc31b3a51b2b3923b74a317b3fe4b2cbd7d7c6aa477e6a7f1ae03d4c0999a3ba1344722b77ffafbc3467bbdc64975719edc78debbc0e93552f6d4a7dea229acb67fae6cd941b9c661ee2ca973d8e72f36cbecd11f580aaa92ca117efbf73f1dffe75542c72b749a65bf}
\pessHexLine{dbba6d57f462306e6cf5ccb27ca85e15db737ddd9c99ba993a63f44301e04be4bc364cd0f19cd3af0b12e442ee8e55b78cd0ee5704f79ea12d0198a677e5e668c10a8a9e9226308abe770733c3473e21dcfef12fadd3dc5d72beb1f48cded237bcb847ca681ef798b9dbbe98aed084c418f805410bcefa072a3228afa2a5a5cceddb9f772c19b56dc17b29147bc13dca558f39ef470b070abd8f087896987fee}
\pessHexLine{fa49c37f01504b030414000000080000002100aa410e4f840600006a16000045000000757073747265616d2f5175616e74756d416c672f5072696d6974697665732f4d41552f4164646974696f6e2f4769646e65792f4d6f64756c61724f66667365742e6c65616ec558dd6edb3614bed7539c61182023b6daa4c386194b0137488a004993a62d7a51742e231ddb1c28522029276ed1fbed297a3360db6be549}
\pessHexLine{76484ab2fc9ba458db1648628be7ef3bdff9a11ef4a20355cc341f4f2cc46907f61eeefd04cfcb0c4f9015090c8400ffd08046837a8a59125da0406630835266a86150b07482b0973c04c15394068119c8d0a49a5fd2292ec1d2f311170827c70787cf5e1c26d1a0b413a54dbfb1052f91e551ef4114e52a2b054611cf0ba52d3072e179c9a42df3811827af2c17c9336693237e8dd96b9ed94972cea7ca26af}
\pessHexLine{95ce36089d6b9e73cba76892d3c1ab649065f449c9e429cf24ce82fc91e045143de87d177d0f83d4964c90db1ab157b8a7e0bd621a52258d25c5a0462383368a5e526c788d696929567fd600d308efbc4469a0d7c8bceb36dfd29f4c66f0ae7914bd79bafb73170a56a04e2c5ef71fedfed27bf4e8c7b7091c12be41b34b8255f4032e959d90994b6e35d333faa8b5bac22ca22f4c02c127965ab822504095b6}
\pessHexLine{282d7043b9c8b040fa21ad98812930e5234e7e5fce9a0059054ea424a44c2ac95382826cf2ac24c3ce6beee4b99d810aa9d598332eb91c83609728c881d32a7625b11be1146550cfbbf01eb56a003101855129442f65c423a7349cf41872990ae20771ce1143b21c0d1dc2766ad7e4934e2a99aa9c626697443a83a90f289a32cdfd371f504eb95632a738a00f679aa502c9671409e6859d25c7d2a22e345ae6}
\pessHexLine{243f469122d4609176704846c8b927dcc25366f105a1e908d483e339ca8e893d8f4a9d852b4ea23e7d75d2c0258d40b4a596142b50ac198eea849c799e9d05e10f57de72dfb9f211e29a627d38a22a8bf7e03708077660b7d38980fec50d61ab43954c32a5acfa6310d3738bf4fc02c7dc50e02668e9ac7e05fd7dd21a0492dd6ea58d69577b958bb54f8ddd7078cf1dafffdc23e73c528ea8becaa875901572}
\pessHexLine{29f05c90510366e248e0186628f560afd41aca43a0fc3ad05c560cc42dcc3aff17667d38211721ae130f313a36b81a08d8752aa87c3cc19160260e8de3886b63cfe7ada585580776766045ae3ae51e7a2737293e611bf5ce3167a1c1399889784cf0f7a4c601dd6a10d4b12525a586b417d43b6d9480d47ac805e63983b12fbbd315e887c49ce2cbe0bf85b35e85b31c32b486110b80b6600f3af7bd02585b7f}
\pessHexLine{ebc94da9a60e4a6286c60ff53c6aad6f56cd761ba786ac7018772be0ce9b4c7ac0de92229dd280359576df316e3efd33126cdca50c91235d98a0a04971f3e95f3a1d5a3df934d6033d867854cad0f8f71fd3072f15bbcfb554a7c6792171ae8687be1887d5185b89d6dbae68744813d55326d46fc5a850be785d3069a8739a7a448c5cdb0c4eb98eef4af90e057caed558b3fc0b95b03ff88a384eede480ebb4}
\pessHexLine{a48068a4284d78e72e1f49ee4602849950b1227e5e92bf276c46ed3c99cfc7e5f24faa5f5655b32ab48322041498b95ed3b05319bc0f75572abbbdba54463717fa7c46d54b40a8f5ed253e6cf47db5f424178dc925bc97c0aa89b309ae90cbd6165067f72e455fb5f63a7c5fd1bef85eb87637f4ffe3ed3d7153076a7be453ea16f05060554d96a635119b7af21d80dace6d23727332b9db78466eb9fa8c6c0e}
\pessHexLine{ef9acef56502fb8dca3db8f9e3efcf2b35332368f3e3ec9ad4b99c249ac971130ea9aef2d66abaada81732322f27c9dcb501046663baeaf0503b86ca598d3635bf70f636bcdd526c0f94eb035fae7aee5514c9dca57a0486ed6551ee0efb4b5bd54ea56abdb27aa9592bb0d5fe9635a7adedb6c95ce9ee42db52b7dda7e799ea462b6b4135d83ddd72563483fd028d2a758ae74a89448d5a43ff6de0d659188b}
\pessHexLine{346bc65c52d6e6f4ce94bb4c75fd6396a658b87b255dbf4ae16f7054f124a057ef6bb7f08da8c1b3af7c7f080a26c1747f7e11f0b2bf424bd37ac26e5dba3a8da686ad8b06761a8160e187b6c1762b68ef3fc1d7cd771808d184243ea36b6693b7cb90967003f6b757bff3d00d5728dfabea6bdfe7f567ea817403c76f93c1da787f01c29b3fff5acc699dc57b6ccefb4b1bf4375b7ceb10d7efbc5043506d5a}
\pessHexLine{03d94a2386f700e40d2127fdcb92116afa165dc116f58b33f85d71ffdac587e5cadbbda3104881865703775cb7864e7e38b7f1e1a2f9b30f2f67057e0c31ead6d74f3c394f1c370febe9d98875bec902b7c6a584da6eb6bada3581d47b5b2cfc4ee048b36145d8b067eccc75555b43a372c94f25837fe724c0af97c5ee3758b7ac9b8eb055213cbe4ff36bbd4ca9df346c007a399238bceb25e896608db7aef8}
\pessHexLine{1bef1d34d2fc8fdbdec9fd07504b03041400000008000000210025dc81012e0600003612000041000000757073747265616d2f5175616e74756d416c672f5072696d6974697665732f4d41552f4164646974696f6e2f4769646e65792f5069766f74466c69702e6c65616ebd584d6fdb4610bdf3574cd1432958621a154850010e201b4e1ac0491c3b410e812bacc895b4ed92cb2e97b6d520d7a2c7de7accb1}
\pessHexLine{edefe83ff12fe9db0f52942cc58891340622793f6667debc79b3eb7b83e850954b2de60b4371daa3e1b7c307f4b2cef8316765426329c94d56a479c5f505cf92e8944bce2a9e515d645cd3b864e982d330f996a448795171621565bc4ab598629528c8607e2624a7e3a78747cfcf8e92685c9b85d2d5a83d8b5e719647837b5194abac963c8a445e2a6d88c18597352b4c9d8fe53c796d844c9e33933c16573c}
\pessHexLine{7b2332b3484ec48532c91ba5b31d9b4eb4c8851117bc4a9e8d5f27e32cc36faa489e88ace0cbe4403c96a28ca27b83afa2af699c9a9a499aa95a0fa652a53f5369ed038099e4a9dd1745af1010bfe2696d1060c57fa97991721215a5aa305a4989e1a918cc60b64f574a633c2f9916952afa9d35d18e35099d689e899419182d2e30c8ac7d56640ecab0cb4e29593b8f52bb40ba59a6a7c268a6979847983614}
\pessHexLine{c9e6f4f6c9fd877d2a59c97562f8d568f8f0c160f8fd77e709d9607e383da30597988c84cbb551f0802e8559207ffc82c39c03c373c2303de786249b7259f5b10c69c0a77570260c40891c66159cb111a41259ceface1c70632932949752180c576e57a1a85c304b1d29d5a50d2671642858ce2b108c77d3b9258758a90a0b606dd81444ab9a4c39f0ecc83b5e5c08ad8a9c178646f442b354f2672ae332e179}
\pessHexLine{6996c9d3c2705d6a6e98ddf93e8a54c90b5aa71a1de1108472200c3d4176ce4a9e5ade0c1c889760a025818b7d10f862515c58ee4f15f6af92834f0bb461be3e846ed375c1640da612e2cff8cc5b7b511b8446ef1cd2701f6ebda7d81373448f61231ed28f3e11b447f77bbd88f02fae8ce5d0884ef95c5488aff24b7a378768b41f351b92fbfd60dc165538db1fe6e7877645f37588c35a0c6cd94007601791}
\pessHexLine{14cc169d270ee811944041514481695f41001b435092f5882dbc15c59d807b1f0f98462ee463044571931c8ab9cd9828e621f05e88339ebaa2f7a7782bdef8de5ea7106f4cf730ef8ed9b1bd77cbfe0da03c324dbd6da588ad0ea89ae48eb816bf4d3972b8613e673477c570d2e2374182cb4f01f136d6b8796bd4c3dcc9d41a08dec0fe1a773bfc410e68ba84ad0a91912ae492deae4cf5db0326ac440d4238}
\pessHexLine{7c5c072bcc5d60cdf8e13ade6eee1cd6750a45a9c2914e7bae3ffc6dc5d052112ef583e45d7ff807abbd2e419ce77aace714cf6af0d2bb3ea203a524fdfbe706663dda7fe411f30b5ddd84afc3c67a0f9c8bbb014c6cea9d93412a70d6caa9a6988ed0b1bc9efb7ec4af4a50016ad2694c70b632ba4e7d0d357d16624529d35a6c96d4895673cdf23b14d56b4813187928745ac32d88308ad82c728b77925b11}
\pessHexLine{25afa26e35f0785983bcc76c093012f42655a099c91bc598840fa382bafbe22cbd9f9e62db2d4d7ae1c09d1c0c286e6b366d7bdb28b5199a7007f1a05ec19bed5536d19c49f1eb9d946a1dd4e4b4b5b4815230d6646f2d480f77b7b5c5376a2e485ee3a92b2c47f3332b0e13f7136f578eb5a2ee9cb292b1468c6c1fabd6e5ddb5437767b95403000c7e434b6668e63bb06ce7ef00e6766a41829aa543bafefd}
\pessHexLine{afbbd1b35a028cfc6976057316bd44b362de3a09d301e1b5225f05b355fe539ff56faa8666b80eceb976258d232a52335fceb64d0442dabea20a9b64bfb8da8123ae6b853954b67a3e1dc79d5c4b5666f71b1c7d17bc65f51e5e16ad42dfb63658fe12b69ba6a32f43b709ebfb5dc15981d7efdc43ced77b952341cecab63f9df20a794af909da44a266dddee502dadea73a475dfff6c73a7ddab9f315675672}
\pessHexLine{e56ef4eea26e6a5db84756c6ed71d80407c11dab67ee22e92a3090295cdb6d61eea08e33fc396f99f18e2b402fb98f6a0ab74d9b1a3d93ab4857cf912f126530fdffc4890b721ba9fdde8dd5b7a79f14c4623065287cc25b12328dbec6af0c2285a42ac4d6493df72f1037afadcce222c8b57d7fded2a126f606346957d3bbd3f6eb885e2d4bfede07a93bc3071072bd3cb6cfbca3461bdb6dbdcfd9f3b69c94}
\pessHexLine{a02cb39bddb0f5afe97eb174426e81dda1eb3b9ac35e07bbf03a684c6ef8a90aef1f9ee5b85f6d6efb8868ae77cd60dcde2cc30df9d14ee2745e58cda36507789bdec5fecf3996679d546dbdb4ac5f98c037f7df6d6fedff00504b03041400000008000000210075aebaaed5060000d919000041000000757073747265616d2f5175616e74756d416c672f5072696d6974697665732f4d41552f416464697469}
\pessHexLine{6f6e2f4769646e65792f5265736f75726365732e6c65616ecd585d6edb46107ee729a6e88bdc484c2c0749e3c2056cd749033869fe8a3e18a9b02247d2222497d95dda564ed0dea3408fd0f71e2527e9ccee52a42c4a9613b7290cc812b9333bf3cd37dffedc1d44c7aa9c6b399d59e8253b30bc377c002fab144f5194311c6619b89706341ad4e798c6d12bcc50184ca12a52d470588a6486308cef4126132c}
\pessHexLine{0c823090a249b41cd3285980a5f71399219c3e3d3e79fefa248e0e2b3b53daec2fe6823728f26870378a729556194691cc4ba52d080ae165250a5be587d9347ea1652ead3c47133f3bfc393e4c53faa58af8894c0b9cc7c72a2f8596869ebc42a32a9da0f9344fcf380ca17f9a4c0cda352e8e95c6f888b0887fc0d2cee293732cecb1aa0a1b4577075f455fc3a9b4a845c6e8f960404d1c1c7e16c8fd2cf4d4}
\pessHexLine{4d13390f90089dca42641410594c5496a90b6725125b91b7441556d35342772c07934c967d1a55e9c13853c93b28e5b9b2fd4814291969c4817b10e68052aba916b981b327bb0ffb508a12756cf1727ff8f0c160f868afbfb7fb68b0b777ff6d0cc76a869a028ac28480972579355453aba0108c1e7d375657096367faf42bc92a0a7eeae29d0a8b8e3a56697e268a7934565aab0b0afd42127af0868615558e}
\pessHexLine{5a26941916e798a9928cc6c8490bcd13a458227d149c0324522795b4115e6252f1acc08956443b9e91b22392c28faf5ec3980a91ba09e6212c7405bc90a99d1967e58031b1e35d217234c4656c57b8831934521509f1acb2624c9c36e8728f220abb80e7c2c68fe525a6bff02c4c83011c5aaab3b1ae44356a1e19829e52947696a39509788eb8777d0ad3ce42e7903b3039c73e26b2993a1b4a8e024f71422c}
\pessHexLine{784c2470e439e2aca1e792847d8e67c7ff83fd8308e03e7c438d4ea5b294a32777cbcc5bddf1ff77e8cbd067f0e642ade79e87d2b687d44d6816113aa4b709704801aea453c7c52f1bef5707845899f27e3e62de24f3e5311e4fc1e63971c60a3da566f03d4245a4e2bb1416ec1c4bdb449fb7c5e0da2c608fc2bc9a708830c33c1730754c62b1a2df3464843c7094b0745c754a980097ac1efbc2f76fa8518c}
\pessHexLine{5e738c8d5935e0206045518ce764aa2fe0ac7b36b6794b230c691b9cd56af942a92c569353c92f039e5893d6c717d86780dce8b9632b0b82268c12066e4ee3bc6e0c9674c3700f31a26d0c8e5ca937e4dff395dc87c7b490f486f0eb820cbb3b0b743c619690f105e8c0270c7ee21a70696886c5d441474e4fa8c5a9c38ea48d79e4eb129338282763d34038726e47fcd7e09505d9cf682878a1a2c9680195d4}
\pessHexLine{c4f33e353a2d9ed20ed24a0b276129af1f80efa97da8bd69b90dade4c075b0ac43ce598ef0bd8fc8dc3a7a22ab2886d431d9ad72d09b5405a57bf03df98003e7e24625685373c9aabf05ea2be18c18c8be8be266357b1b5d43c4d1b8a3c76f998e1f7fff639ddaad76f06a88dcbf78495c594ac2517be4d91c9268c5e0597ae2ac9a8dc6bcde98b8452ab0cf6d27cc77ee7923bbf00eb1f42cfd805a85ddc558}
\pessHexLine{8b2299adb0f405bffcdcf67663b6eaeec0465e276e50853bc12c1836a9de94ce2b392f89ac2ab2399c3dab322b691971d62391a6fc5ee53815510772b7d0de9bd0dbb6bbb7ae401b8db6d117eded15127e7a6b6f0d047776e71e6033619abe9e095a7167631e7e8d42b59bbbb64b1abbe64c74ad6d55d06123bd1a77c3cf7a7df39a1376458370b008bb03e33754555e2b8a3b83d4ab6070ee079b15b9583a75}
\pessHexLine{6d920d377765d654abde33f96d6e3d28d8c444b4e5a22e6def968b5bcf53fb5a2b395dcce879641e4b6dacabf1aabb0d5ad4e531d86fb0da18c9a9d83e90559a7614673b7ddb50e28dfad6aaceda52ff7b65de561b3f873d6d90bbfcfce7b2e9ceabc5d2993b53537f46a5136a7d3e8719e9045f4de8700a9848cbcd5d27cce7aa3ae9ed9bbc4b96bf2c07ae4a7aa8f9baf3e03a815f9b7123f413168946b4d7}
\pessHexLine{2d595b0bcbc2712ed334c36d3d073f0beb4cdc38aa0d22d32c316b10ecde0a7549c6ff8e2ad7c8c56d91e78a605e3d015cd75bddf1d76702bedda32e5ebd8fe33300adec923b1baa92efad9cbf3e148a6f51409556e6f203196f38b23eebce7c84f5c45d571f9be1aa55f8016fdc7bbbcddd15fddc7b449f7c21979084d1d6befdda57ba5936f7eeb185f7d961da66d01d18f22ddae2d1b78b9a6de6f6ca76f0}
\pessHexLine{eac1cf05d379bdb5eec28e79228b69b3310b07373b2f094d122d2da9527c0b2364e13766178a948ce5d9b18616ecee5baff5edf7bea2415d9bb25b6e3fe4a58b2f8dc34557a877eb2ef0e36f7fd66bf04b0eea54cc55c55a5da8c2b1b7dbc74e6ce6c662fe34bdacaf7cda5eeb62ba40f9625b69faf5f75f90cc4431456012f59a94dab62e1aaf5fce827bb8d785a12c2cea09df35afd393611f78810e018e34}
\pessHexLine{4f4dcb332dc9eee3ba3bea7f00504b0304140000000800000021008115b904fe0600008e1b00003d000000757073747265616d2f5175616e74756d416c672f5072696d6974697665732f4d41552f4164646974696f6e2f4769646e65792f536d616c6c2e6c65616ed558dd6e1bb712bedfa798837323e158b4b40d52c0a90bf8b86910c089f3e320c1097c0c7a772411a0c80d976b5bfdb9ef5bf4b239af9527}
\pessHexLine{e90c49d92b452bd5a87dd20648b2e2cf70e69b996f86dc1d6487b69a3b35997ae8157dc887f94378d9947884b21270a03584c91a1cd6e82eb014d92bd4286b2ca131253a38a8643145c8c510b42ad0d408b28612ebc2a9735aa50c789a1f2b8d70f4f4f0f1f3d78f4576d0f8a975f5def559708272960d76b36c66cb466396a959659d07492abc6ca4f1cdec404fc41bafb4782ebdf85e5d61f956957e2a5ea8}
\pessHexLine{0bebc55bebca8e4d8796860d1a5f8bc7a6b02559f16fe59f488f357d18e9e647f21c75985366b290f24cfaa956e7e244165e1574a23924bbeb2cdb1dfc23fb27fc079d1dec0009a67fa529c15fdac1b9f250b13e30d6aaaae15291a18d8729ea8ac0fad0d0029270322538092f8f4e6a78b77bf8fcf8847ed604b47448e839455843a91c165ecf61ecec2cc018640f1c8e354d286bb212c7ca28fe84f74f465f}
\pessHexLine{ef4025e920e1f16a2f7ff870907ffde054c0f7d6b176e0a59ba007d66127a9c9c341d58cc56b7bc9b3c9b5120c4ea42755604a51108c2bacf1ceeaebed5387986c6501bc2e5b2b81442f0b60c81254b671343eab34ced84b706ec9ad59f06b0d3f10ce6131211dd051252d527e1ee333984f83a66a127a95b30c5e8d9574e4633dcf242bca885f72c0d402087f28942b1a52c8cf2b0ecf2b8c16443d4862046b}
\pessHexLine{704971055aced98b788126bb9c620c69fee583d740d580b3cacf1ff1a09b035e61d17852828c27a50bd28c1cc406d831edb541154a291142dec819d69446d80eda67076fc4415906d78a27aa3438a795d6b07e8d97e7944e758a81ec423a15467e4473a19c350c23ecc1b19385c66714f15a04fdc45343215739f49277fe9c65b6226bd625419848e942d922385d5e5758c489e5146c9bf07a46d99765154530}
\pessHexLine{db4ef1497f0b4d8e295f383b7172063f0637907e24e5e70ce84f8f71aa69e488d1ecad39167ae4e8a7c9f3d18ffd7e1ff6c2f637140264c061f228c1671d25de8c378b199b0fd1feb09a8e7bc97978149c2a0a49a8aa82f2304a15de2637c0de3e6da8a2d651b34d1bd319c1e7f50d0214d433b98ac19943a9d50f64f33d83215e2d0e5ab3077aabae0947f7134ced60ead51eaba0505c12b1398f8836666c75}
\pessHexLine{b96a6398c22b8a7e58587b4b10db1a6c033464e3a125f9778e68074ae2e6c8fd84d82bac89cb0a7c61ad16761c8f0babc58c8a5c2f52463491c5ef47042348ad406b59737721576245b0fc1fd191baa1cff231dbf25d38bc376e0c9cc1feb730eac37e5c29349a096bb4018ccf249d3514e5d9d65c5ec1e786a5b87873211f845240c23e34182a4da851a94e12ab735d28a940b95093e8a767568f658bb522f5}
\pessHexLine{81289c592ea2d83b8b937b40fd02f472f82f0ce15f646eff8f033c8ca1f1fe340b821785aad72df92e5970f81903ae3a38054c50a79f6531da26a14405f66770cf982f36a8dc0b057b69e6da906baa593a2896788a9af093dbbde3c6f3483c23c94b4144709e15dcada5d96f1e7ddb1a8b6b79cc8d759701d70c7d3bdc3b087748262f1c99ec59a2d7b5462596ed75168f2580fa827aab897b1d805feb8ecd1e}
\pessHexLine{53dc1b8c393bb659bc62499b0869e5a75f7e5b44d867ebb652c27085073efdfab19be997ccdf0987ae27bda5859f7efd5f9621359491046e48e1d8e072e3927860afd5072d7b751412b535c22b46308cd4726ca8750f979f46eb4121e910de14c1358825f5ab8136f6426bf88e7b445e5e5b8dad5e7d95613e73cee8b60413167364a971d446906308fc9c8fa78b84b84ac79f026aea55b733d1e83e9868f4a7}
\pessHexLine{99883cda4544a34e221afd758888f5dfc043a3dbf3d0e8cbf1d0b53316ee5a94df98e926dd13b19cd0cd712aeb9414745b29544dd73890fee6d21a92622d5e2d7ad802d8261a5bd3c92d82756dd2a44980f78b9d22909c0837c05e0c7a0a0af121c5737752f4af6501889aee621a437e9c2edaf2989237eda3bb84f7c9949deebef8b4231abb232f71e7ad51dc46f2c98ef5e4338af60dff987541c58d9631d1}
\pessHexLine{0762bfe1f9934bbbccf3fc6ab181e5f3752c9f13cbb765f0d3c9ad458c62123c5f3c92a4c791f88e815795565431a06e9cb38de16b39e54348b54760ece25189da5472982d18f3adb522bf6dadc817b562267d316d798c9fb668f82712497ee59ac130ee80280c1d1920654c7ae773f69a2ab14f7371d169d8f7d5621f2d5b6ce31d61ebea369a88bb1eac9cd69a0a01b6bd56e5f751abf23f5dab282abb6a55}
\pessHexLine{de59abf2bf4ead62fd37d4aafcf6b52aff72b5eada19ed5a951e24f9c934bcf786b7cf86c82a3ee0eebe7bd47ed06c18345e9b52767dc5e2833655acfc5e2ad6a75f3e2e8d7c75e7356ca972edb42ada5d8866aab86b995d857605bb077f2fa4be54fbc061ddd53ee4f7d43eac0f6afaafdb8fb4ebeebb8dd05ef0477a0aa7cff87bcbebfeef504b03041400000008000000210061718172c603000018090000}
\pessHexLine{44000000757073747265616d2f5175616e74756d416c672f5072696d6974697665732f4d41552f4164646974696f6e2f4769646e65792f536d616c6c2f4269466c69702e6c65616ead956f4f1c3710c6dffb534cd53777eaedc26da4205d4ba40b021489922650a52aa2c4b73bc759dab5576beffd91faba52dfe633f493e593f4b1bd077b40d3141509c48ec7e3677e9e19ef25e2c8d49b46dd2e1c0df22165}
\pessHexLine{fbd94b7ad7167cc6b24e695a9614162d356cb95972918af75cb2b45c50ab0b6e685acb7cc194a5fb54aa9cb56592960ab679a366f0529a1cd6e7aa643a7b73747c7e719c8a69eb16a6b193bbb3e8926525923d212a53b4250ba1aada348e2424bc6ba5766d352d6fd39f1a5529a7966cd31fa73fa7d3a2c097d1e9a92a346fd28b0afe42ec25df886fe9576e4c3222a33921a90b722b93cc94a3994ae6a5aaa1}
\pessHexLine{ccbaa6cdfd7e2bc4d4799dd62b5d43f60c29d24a156e61472181edae8fb55a1a47098df1ab74ddba8f14349be0b6324d21720928ca6d485992f3b9d24c66095638dda674e97198b2342ba56fe997bda3f3b7976067411949975cb176049d2b0548ad139266a669cccaab82f9ea747c30a25ad6dca48ed793ece065921d1c5ca774ca9a1b5976b2a945065e52c379db583013b241c88a9dca2937f7d9a701bc96}
\pessHexLine{155be8e63eef2f40d646e7a642fe7286abb51c4209616ad6f45a69d96ccee48ccb6378153ed1f00f17af954b4fa5e38b9a733a972e3df1bc3f78c942d48d5a620de533f7f7065f9af436d2002cdf14e0e3e18e873439a49ec57b8c697f27ca02e5fbe530d95361b207617059cf8a327e22a7135f46835846133a41830c32fa0dcabf434a0823083f67a8071a3cc5ec01037f2e76a8398588e91205708860b879}
\pessHexLine{4d57d7c425cae02a5d773caf7705a127fe5150f61c41d95650255dbee869f2d50cf3ef9076f80a82728dd33aacdb4b1acc365095ab8287d7c1378bbeebce311a5f7c558011615b678ffb6e7683ed3a606624a133792d7347d6d778121ae9aef3199307fdecd0ee400172dbdeed0f9294d04b9eec2c60f5902ca00e62a889aff8217dfee3536c52fafce75f48d27fdf618f0b1ebdb7ff17f661e7701892dd1fd1}
\pessHexLine{cda84b39a63f0e9678cbb0de97623045dcbb2ef7c571efb255f762e48795b156a1fbbb834e246a2de55255e1224cc5b77218c91e63fc6dc250eda086c9490b3c15ee0efa1634caa5e50012c3b0927d9437d671fd80e6205c16be7a488781dbe39abe878b7d51c3c3d5bb8af74745f2fdbb8c11e29121fcb0cbe5b0d3f9012fc0dbd679533cbe3b06eb1bdfa8dae12195e54d0e18db703f7cffcacf8ece16b7ed}
\pessHexLine{da62106f6be665bf5a6bbcbaa87c782af47478b6e25b8209ef2432eb17eca34a7d0cb8647d0b45ff0fe2c9bfb14bbbe3621f3c8b5161518828e7724357bdc3aee362180642b02ec29faf7bdbfe06504b030414000000080000002100898f0624fd040000a013000043000000757073747265616d2f5175616e74756d416c672f5072696d6974697665732f4d41552f4164646974696f6e2f4769646e65792f53}
\pessHexLine{6d616c6c2f47617465732e6c65616ec558db4e2347107d9fafa8282fb6b00730d146eb8495bc08109281dd40b4abac88d59e29db2dcd744fa67bc096f21c29aff986fc43def329fb25a9be8c3df8eeac1390409ee9eaaaea734e5795396c0667329be47c38d2508bead03a6abd82f7458c5d6459089d2401bba8204785f923c661f00326c814c650881873e8642c1a21b4c2234878844221300531aa28e77db2}
\pessHexLine{e20234ad0f7882d0bd3a3bbfb93b0f834ea1473257ed692cb8479606cdc32048655c2418043ccd64ae81510aef0b267491769261f82ee729d7fc115578ddf931ecc4313d49115ef258e024bc4bc93ebc1d0c14ea20386c7e157c0d5dae31670928b3d67ce2b11e810dc2f2a6b49694b8d22a08ee294ff311222922a651d0afb2d92b96227dc81121e38fd25a289d179109aecc81ad958910789f11cfa382eb10}
\pessHexLine{ae34e03893cab9e239b0481794cfc7c3b39bdb7bc2a7e268207350455fe12f050a1d447284397d30e1742e13f87479fc6d033296611e6a1cb74f8e5f374f4ebe79082d7482b254440756115b0913d9d331659a159af5891c8536892090190ab8613abce0638c3f58c0cec932c6f82d1de89250b9cb3032f836a7e8fad358f8cc2990544147c90c89a402879a053f04ca35c6817b7769316e43cd11d33681ebf0}
\pessHexLine{f9b73f9c317cfefd4f68d9e70b5252ad053ffb850338b67601d04fd784ad2d49126a6fb960f9a4cbfa98d8752e86e1808bab9870e57ae2bcd5ebe4e657386a40afe1733d7d033f612ec3a14dd0beb336c7cf6d6e052e98b49e9bdc3f2d7a29cf70d2002374a5385140db8cfd054b148698f0146afd09c81487aceed0760a75885ba8475e7a2cc991c5135074663ee084b8113b1744ae4f8459762df809a629ab}
\pessHexLine{c0df531ab339066a56ccf454a1a16eb1ae397fed6584d03e17737e9556da76b709e5d8aad0ef1cb888f6751d9c9b53f7f841e6f16da16787f1414ea13f21af5c10228f2ce9454c95dee8f5df7fd1c5a3637b1eadf4adf2cdb33b73c55b75832575664f8f6bcd2dc133737a5c34b7f49ddb4b313b262015332a1f9a0a1241e20a0c551daa6fcfeac272d6121443826d3fbcb5371012fa68c6e1c95ae4e1fbefde}
\pessHexLine{50b917fe9d8b6adec58aa40e522413f8348bf5e0d648b6312e8adced2e8ca3294a4f123e82bd50cb7119f7fa927ad3be8071361bd049a9858daf8b44f38cba20d5957aa88ad457af97444b0a04539997431509a95f082d137a3960c7ff2d60e7638c0a8db66c4a9a6ea83f24d5deaefcc8429d7a564da90051cb2d3b971f1fdc9ce14eb9357c766fa156d64f3b5950f72e0dbc7d48303cc3f8cb5b1ec14c9e56}
\pessHexLine{30557363cc05cf957e67312e132f13acc3c181cd648587d2de5b6d8ad4652b0395bc995a6bbb9ec294def3c85015253442ba26c8cb03e2988637459593e40066ca61f4874784e01311592d1b8b4ceed80cbf984ee766ebaeb9447acb409f91e41ba9e7c06faf34d4f91d73bdb572a9164337a689f558465363dc989f2a1ec8856b92ae415ecfe2f7ec9debf93bb73c8d59897317d48fce765eb7433123bcca52}
\pessHexLine{27b878de36ed45969a25eb09dfb58feeeb06efcc65b507bfde9621c38edfe849329c8cd8a3f94e4697dbf8591c2a762c05a5c794c7317d95d8e8d23b28b7256c873cd6150a70d3f2bc6cbcc6ccb435558be2e32563c41279ec3c4eec4d1fbb0b64cd18f26a27c190a3e995b62fc8cd36f229c1daa77e96f9dc2ca03599ec49416ec57eeddd4246ff66d47a6125ad1ed14efe17315520dba79e56b8dd2ca9f5f9}
\pessHexLine{6ca52a3ab2fdb3dd7f68fe01504b0304140000000800000021008026a6bd19060000c317000044000000757073747265616d2f5175616e74756d416c672f5072696d6974697665732f4d41552f4164646974696f6e2f4769646e65792f536d616c6c2f4f66667365742e6c65616ecd58cd6edb4610bef329a6e88542253ab68b16519a00ae6b0701ec38891da468e00a2b72282db0dc6576979695b6d702bdf6}
\pessHexLine{19fa0ebdf751f2249ddd25f563d31663b7697d104c7276febe6f8633dc1a44fbaa9c6b3e995a88d31eec3cd8f90a5e56191e212b13d81302fc43031a0dea0bcc92e8150a640633a864861af64a964e1176920720788ad2203003199a54f331497109969ee75c201c3ddb3f787e7a90447b959d2a6d860b5b7086ac88065b5154a8ac121845bc2895b6c0c885971593b62af6c42479a179c12dbf40931cefbd4e}
\pessHexLine{f6b28cae944c9ef24ce23c392d483e8ab6069f459fc3b1d3c434a83c3748212809ef51ab3efd837d6032033b5360999ea08577d5985b134567e4ab9d6ac441c92f94059ea1b4dccee1edd3edaffb50b2127562f172b8bbfd70b0bbfbe53970971c26f87b0a76c6edd4851b096e513301c6393498f18cee7fbfb5fffce48cb264ac49800c51aac69a494a9f818a2e941473779aebdaab68a674f608a482b1d25a}
\pessHexLine{cdc8c2140579e08c7269354598d24dabc030cb4dee8fc304a5379eaaa2649a1b255d360516140af3e972d6e760aab20c16d7fc5cf8a47260695a1594457fcae32359818630c755586ec1422ae9fca82c1b13030ca64e268a2ec8317fe72794175c2be99c83219c68960a24e850245894769e3c9394ca526370fd972852254a78ce6c72c82f317be37c76900fe09498995a1f0f1384493687522b222db4c111f0}
\pessHexLine{4db94e2b6e13a0d832ccc3dd175a4d342bc89d38c80e9dbd1e7cf8f57708373efcf607ecb8eb08e8ef90481eefc08ff5c32f60bbb77806f05a728273be1f2c51514d94269e144f99c5a470914208b59607885f3a361eb1b9aa6c92324a214fc97bafbd975855679ee47f86077d18f5eb601e3f811f88e1491d54b8eba5b6d7a54e24b608edac0b9dcdda343521eef6c195a8319c50a483eec42113061314bc80}
\pessHexLine{783c0755e084f5a28898573098785a7856bc70da4675d5982b498e3d4874b592e99e4f4d1c5c1bb6e5bb07c3e87ab293570b1bdf7249f78fd818c5013132e37292e45c3e6bea3b24b786205ea341b012dcf20f7ab04ada20fc864af5a4b244f44666f818c60e53ee087cc1c428a5b6698236bafdd79f80978cf8ea215bc98ebb5e26a7c9fc42dc61b7224d97b7083b0c5784e9f2aab0af9c03eae1549bae7ca8}
\pessHexLine{5a429aa7d4c6998542191b3a2235035b110d25730d18f0828237be706e00d84b8c5255d1ef987eb37f14e94d1825defc3eb94f25a433af7eb70328e994c909427cbd92da557a67f40cdec6ad407a43b9eb97b58eed737f22c394de2deb26af95e5068b2d5458c8072bc4f03ac290d16f1e3d69b57cadd637586ee15577cb37f125c3d24e47f82ea8329f9a2d4c54d491b30367fc3be70ac479254367a386feb8}
\pessHexLine{636fb89ab8fb32aeab5b9bf9fad14cedafe9de28bf1390d7b9e840ebae616dac894ed5d06f6b9b9e6f37b3f55a1cad45d2358e8d15d6a9b6fa6d1dbd431cbecb9fad76f115cafad1d84d4d34974ce835299aa198dcd29ce6dd66382ac2447de207eaa6023a57a93f5d999bea344e953496c94521d7f209a5f89657fce679aae33445854a07e29bcb3b0e8bc421d7c6fa86054d448de7bd5e62f0dd867e531f5a}
\pessHexLine{91bd4dba367ac46eb619c075bb9a70d38d59db050c8deb0d6e83a06babd9690678696961a3a9da69b3da0d0cf4d25f5b21884bedaff8e3552edc6196fb77d870e781af95da2db02df35e9f5c9b046b2d2bb3e0b5630dcde29be7e1bb93ae9bce56067e943bb7d1b197d0ff137d6ab15c2e3441fbf1323d233f528eeafe733db99ed347f5da564f9c02b3096a9a4a3582db07b9c4b01d639ebbbd9244d864a269}
\pessHexLine{e9b0d4cb684df61ba3db954d3536047a458dba0b9b17edf6d3d3f90e445cbe473acc289df8b454f8c512c28d0dadf5d83d7bdb8ace668e32b476864f256fdb72d5bfda114c335086d97413f6771e42ff5b06741d43ee43aff579d68d2a9b2be8fc0e88b544332214c334ba696be8c37125e8fd87c1dd11cbb2f3fa0d0995e4b9d245fd19287ce782b099e64a083533906b55f8376058799b0f47619aaa3fdd75}
\pessHexLine{6c2077db7cff178d64b9f23dbc1fde2d58004c1975ea69ee5a90d3dee1bbc18adb21b8cd5d6c61a7e05926f0e30d352a178a04bbafbfb7743a12f39fcba20865e67fba7d5ffd1b504b03041400000008000000210096fe71e6f50900005d22000046000000757073747265616d2f5175616e74756d416c672f5072696d6974697665732f4d41552f4164646974696f6e2f4852532f426f72726f776564496e63}
\pessHexLine{72656d656e742e6c65616ec559cb6e1cc715ddf757dc203030630d5be2403012c10c40314c42847a913462409087c5ee9a994a7aaadad5dd24c782b68697d965e965922fc83ef9137d49ceadaa7ecc9ba4ecc4806d4e77d5ad7bcf7d9d5bfd782f3a32f9dcaac9b4a45ed2a7e193e117f4a64ae5a914794c875946ee65415616d25ecb348ece6426452153aa742a2d1de622994a1ac64f285389d4852451502a}
\pessHexLine{8bc4aa2bac529a4abc1fab4cd2e9c9d1f1cbf3e3383aaccaa9b1c5b3e62cba906216ed3d8ea29949ab4c46919ae5c69624a0c29b4ae8b29a1d6693f8b5553355aa6b59c42f0ebf8a0fd314bf8c8eff70761e1f99599ec999d4e586cdbcc068bc2fe2639d9814d63c57e5ef450969675264ea3bc1c2a2e8f1de2fa25f126442fbc43a91b0f4469553128c44692c2cbb32d69a1bfc71636c1a4517b05224652532}
\pessHexLine{caad995831a35cdab1b1b382ca1b837dd7d2326e17177f2411142f0694346a2b3d61aca205c124c67cb804ca545457a5c5196c319d43374997137ad41141133aa0e1379af668ff721031f2a5b013597a4be0b782aee60414c8016de812ab2f49e8d4b969f1685534d6466f01c7fe1703ca05ac8a4b79fb6cb8ffebbde1f0e9bb986dc752c52869989fd438d314a17009f141872b8548e2a3f85973143f8de9a4}
\pessHexLine{e4e3b429231f2e2c883d9000a4122e64c86a27b0faf2369c962a5bce59484c7081955e0cb4c9ab3262f5ad728861d7aa8903a78ebc05a830b50901fc5d0aa5d9fc4c70b845f9d46127126b8a82d8957340a12c99712bd1a1184c1505f4c8c495cc8ad805b61633592059643724978318cb8c66fcaa525c21630a99f890bc1656b927efa5be56d668e7ed67f40af190c91708e62c96b3bc9cc727ec869c0de09d}
\pessHexLine{1fa2c8e452530878c47bcc017f9ecbc4bf38ca4451a8446450c758a03b2b3801f6e8a40e7dea44d14ad0e4a130ac421b13ac4e650b4f23f05555c23e7aafa1ff4b517ea01e3c5c4afc426a201327aa8009f0627ff5113d3b88286c88f707f4f1c77f841fc3f81ad1f088f6fbf4190de91bd203961e43e55156d2887afc0b9938cacd0dfe65f91f7ffc67df5b7b810c0dd9abb44b5497a719ce0d918daa77cda6}
\pessHexLine{7100660a0fb0b4366dcfa5cbd77ef966c35da9a15eb09bad3bc506eaad710ef5d870c92fb82ce87edf5bce4f3b65c04bd4f4a85b04da87d870af2d1e0bae935caed9a5cb4510b9c149ec3306607acb1d4063c4f666db5f879ad8b1de69f7955688adf991b249a54a6aa2903562dfc98c7c60bbd570fd9b0ab97e2ae6a62ae344205d387857e08a6f545a4efb716942b679f84265f6b0af9734ea8703a9b7c181}
\pessHexLine{1a31935b75cd310bf8668281187520eefa784b6c3b8b5a1f84b4e82df9cb3faeadbfe37272a7f611350761276dccc3a0e0011a03d666c8f2b1b2c0074fb6c80e4b51a00ccac0c6b5ab0a3be17d6c9f229f681acea28524aead4d65a252490b19fe6558bacfbffaec61e04c9ffb94ef98db5985aae08e09126a532984f17975f5dc61c3fafbbf46120b4756baee63aba4c11ff5262833a84f401181fead9013ee}
\pessHexLine{3c1c24b58935460b4aacd8d87df96517b73f718685b3fa3b8cdeb60d28784d7e1a1882be5d02d33d72372a2e27696a8ba30501237ea16b31cdf22b9109263c4b9142fb2d920f0897472d729fee876eb2517dc026cccd4c4e44631d0a1dbfc3ca893db413685169c2864afa3a4207bf093f3fabcfaa1169648416fd6cf1c403dad81f3bda1460cc02c53d9bd35b6e93205b23e8143a6895757ea09d16321bb7af}
\pessHexLine{be93d60c82e1fc8c7fb7eb59925bd1bec3a356162fec6ce647f2db911973cf6e0c51c569f98eaa826b3b631517f3d90cbb449e4363b49634061fc4837fff2b04f36a58a1ad9bac6232b7105dd8e1a5fc4ee920a44e8880682008688675db9fb8cacf3d24d0e39a112e31779db6bdb3e8d028d7257de7809ecf97ebf2082d22bf470be1e5bea36d6c58a1c81fdcb10970388468582f72d01c3a027a52071fb282}
\pessHexLine{65f997f3b60d385b068bee70cfde45d4b288c5e619dce3713f766b30c9ed3946bfc0d2016e8601b27083de2217ab893b79e2be0b712f75919cada127614ce4754b7c630df635e3c1cb0e678fb63763c7526a6d1cbeae269cbb88d841589ce82d31d0db1c6c4b3a3ae40f3546fcd25418ef19cf31662b2ec038184c99cba2d0f310f7de354c8da11a2553a127f530eb7d5c0fada74a4b4c32205725cf6a988e65}
\pessHexLine{336b090beb2cc0a63f1b104a4cbb9834c1d3fda07c570f8e588b51ab6eebd0f767cd43a4d23c971f3c60b6f3f839e64e3b3fe5b1edb8766eb36d474cd46d28730ee25cda4055d7735594e64693c05efbb5c8356ac5a0b2e96a1836229abd4bda1aed85bdc64a75bb7ce4d6305e17c7ae516da84ff49fbfb5e0a183b5bd766b15e2b12eb4ac7aead980f8b2313d7f9305e49760e86d4f7a1d86c06317ccda178e}
\pessHexLine{c420faf9322195e0fa4881b135337f97652a8bda2593aa943c01872ba9cef4b7254ebdf49197de04a7d7726c92aac0933359e008f8040af1aaf8db30c36c9e8efa7570d67b5f1b93c5fe142f769b6763c9071d19f4909ac20cc16a36cb624f67e6e64ca175cab5725a66c59260e8e71d6ed4536358e5da68cc4d3d932e558209f53f0f83e120e8084f69b0439961947fe202c9f7364f963a287f2a52db51ea74}
\pessHexLine{b61d386d96d372d0078bf81fa9b2c828375188b075b0e186a4e683eb75ee0e1cf5a3b0a133dd8f9c4e3ecd985062a8f08f5e5459a9f24c2568420377ff12cf445eb318ff8017fb07cc52ec0dbd9d0ed6719b6e2e2f739cee3b96e2f97e4b69000cdf0a7fedc824373fd99614b4c56542e9ee37b75796dbe5a2b2b922f47ccec05b77c9a975a9dab497fb579576ee70c8ee2a920df2a775bd59c19663ad65e90c}
\pessHexLine{6bcdd4f90eafbecff37779a9c49b1968882fe51598e3d1cb5717bedcef8238d1a6fcd951e6433e01de1e0f9de18f3d9ef63abf869d3af850f05b0c56a1bf30e3b1c9140730264381ff67e81245db3ac3152bd379cf379c83eaa4119e246ef741e9cff8d9dd10ce79a0279e761cf0a9882f585c834e6f3f7effd7660617456192770d8b81d5de7633eec25e80c9b49fa706617e62e6e89c51108fe76e6c355aee}
\pessHexLine{f243a7c0ae78e16e6081136352eb22c6a1fbab85d07dda86ee6a077fc8312e17eed00dfdae2516b3bdfbf92dffa716b8dafc58a511ab540b73bd2d937a8201a96d6fed55546874bd7553bc8b1c30669f5d4c9941d31b6edd9dedd7ad5c6a804ce7f7d2cafa293e95397fd3f391daf4c010abcd55cba0192f05e502b53d93197fdee3e9b4ca3886934ca8d9ceab15af9e3ff39e612bb20adaa42ebf7eeb05f0f4}
\pessHexLine{33e2cbb9fdfe030219d360f2131e7cbfbc6be334dc97df255a17836c45af5105cf0e1648fce6b0f4c10723f0afbf08de5e6474db679a4fcddd4f53157fa0e58f53e12294ebd8c2855ce1ccdb1521cdb7acd5f0583fb71f0456f3f187bf3fec1b5531c7c03c3b496f3b9e74b96a859e400d27be1335f565bcb1dd1bcf90b5f5fdc0c82ba7fd124eedb50bde75ee3bd76a3d6ab50b8a44112a87fbcfd62fd9ff05}
\pessHexLine{504b030414000000080000002100281d62dffe040000e911000042000000757073747265616d2f5175616e74756d416c672f5072696d6974697665732f4d41552f4164646974696f6e2f4852532f4272696467652f4c61796f75742e6c65616ecd97cd72db361080ef7c8aedf4424d2c3a56677c50c707d9759bccb899c44ea7878cab40e4524487041800b4ac5c7bea13f4da77e99bf449ba0b900af517d9c9}
\pessHexLine{2453794c49c0ee62f7db5d003a1e4617ba5e1a392f1cc4e900464f47a7f0aac9f00a459dc0a42cc14f5a3068d1dc619644d758a2b09841a3323430a9455a208c92a750ca149545101632b4a9913392920a1ccde7b244b87a7e71f9e2e63289268d2bb4b1e3d55af01a45150d8fa3a8d259536214c9aad6c68120175e3542b9a69a94f3e4a5919574f20e6df2f3e497649265f44dabe4d9f54d72218c5926e746}
\pessHexLine{6673d23f1e7e137d0b378530e4445d2cad4c4509a558eac681cebd53a405296bc1acd57a4da32be15c629959200b50ea052cb4c98ea0201eed47a132d00a2193c62d81ecd6647a265de2cd2c64e60a0b955892409ea3f91e9406bc7746b010484b6c08aa23ff1c4dbc6b4429dfa377ac102587487658cafa31a91c9a5ca4080dd3cfb5f1c3336d8c5e6036249d9cd29436c61291e80d0577727a04b5a8d1240e}
\pessHexLine{efc7a3ef46c3d1e9d3dbc47356a2425bb3b91ede4da624a655aa2b0a4ccc288116539e8a225da38273a984595e891996972495493567ee43b8c621ded75432c1738b15ad2053a678ecf9d5429aae3256b8192ad03f9ae82d4b1d93f8db04a00fc14f53511814d93280982dfd4ca36c5d3256c5590809b29aa7a216ca1d79e245328d9672e12837aa21a2aea10c0b788f460f536d2987c2d27ac4ada2b83d0b20}
\pessHexLine{6419e66d9dfc64745353b410735df888c6f042b8018c23a057a8c16b9c4b4b39b310ff48b1c623f88d090c0641e3df3ffff0c2d09be68901fcf3176c28d0c8b9d6258ccf48e5f25d23ef92dae8ec42abb981b83f50553085e9a01b3498975e75103273794fe1820d5dd1413e0e05bc4a04b6c93ca21a7645485233a3ee5e6532b2c485703a49edc98946c5654c8ddfa538d8dce0d655c95e6edb0505f143600e}
\pessHexLine{0299981974cf5caae719f92529b420b3361494678c862895bca6f721de4871e729012cb1aa0414c69eaf4533f59dbe2fa67823f495bd24a89df9912741f3099c502454d2a49a1642cdb11b0f42275be224a82b9c8b90de09edc1ce95d47e2a9342b5cdc0bb4dbbe375fbd84662aef4e29c84b642885975ecab9179d1471f07665e7a5f64bd645c61eebcec237312d0b1d2359f3fdec40394bb86ea8db32a7b16}
\pessHexLine{ff2a0dd2dec6bb5212285d7a483cce8806f45aab8403d5b08bb713668e6bc057c7c506f167347e08790bf3eb335f59f874e43ea42fc29ccf56abe930a2a3148da2fd2a6c5f7cf0ae33fe81c777427e34d30f55f848a8fe418a9fbac984ce9c72551deace6039eccc6378e0b6d977a7dd0556cb7082125e39d83c0befc909fddd8992ee14d62361f0f47d73e3da291c96eb9705693fa78be4fd438ac52f730653}
\pessHexLine{b26216f0669799e9a6e6ed16d2b6f50e320d09f95ca85da31fa63a7a0cd5d1ff8d6ad76c3bb17e36c5552b7f383eb7118e1896c9cb7d4db4e0900f9f71075b82edb4d0da63d81b1dd2f13cecf236d8e74b577d079d79702d6dbab3e6c73e3756e9daedc721f8bd357bf791fd5797bed8872bcb769a38c26926edef9a7eeeecc023fa998a67fb516d264e049fe9d6fdf77e9aad4c1706b96034b0bf85a01f0f45}
\pessHexLine{8b33e55bf7c4cc7969cfa0683b6757bd1dedcefc2d08e70dee85c1d28769ac13880bc5fd257c94b343c5f35591f4837f001351d7259dac0a579fd9329df81fe5e50bf563c03eb1bbfa88f634c31723b4d6a83bca866e9efef1d19ff1ff01504b030414000000080000002100c954618b7f0a0000b033000043000000757073747265616d2f5175616e74756d416c672f5072696d6974697665732f4d41552f41}
\pessHexLine{64646974696f6e2f4852532f4272696467652f50726f6772616d2e6c65616ed55add6edbc815bee7534cd11b7123d1b1b6c8850117b05d6f1b20d975ec2c7a11b8c2981c49b32539cccc50b6b6d8dbc5f6aee8459fa0401fa1bdeea3f8497aceccf047144953b2bc6d13209144f2ccf9f9ce3f8f26de85c8d6922f969a8c429f4c5f4fdf900f79c4de319a05e42c8e89b9a888648ac9158b02ef9ac58c2a1691}
\pessHexLine{3c8d982467190d978c4c83d724e6214b1523549188a950f23bb88ba744c3f5398f1979f7f6e2f2eb9bcbc03bcbf5524875529e453e329a789323cf4b4494c7ccf3789209a90905163ee434d57972162f822bc913aef98aa9e0fdd9b7c15914c1379106bfbbbe096eb298eb3d9e7b9b8692252cd557310dcd873d885c88544b11c7a0a10b9164f1de74a894ebe0294e2e8464c1395821f836e59acaf5059761ce}
\pessHexLine{bb6f879f5320a782cb34141132e91ef08e26bff07e49ce429dd39828fe30b98b45f84702bc903bc9a30523c25a50b230970ab826ca28dafb083fc6e29ed034224b4009b9e7915e2a4225330f848cc73c5d98ebf3580849963406a189989beb02a0c5531a7bf7424601b99262c55212520014d76bc23e0347a018782043753826804b5e18cc900e51635e26c542d244596e05a0903d70a5f17c7b6a406ef803a1}
\pessHexLine{4e4e200ecf73f868c4457c2770bc87677050295e89b8d4eb49680d4b5634ce19f9047a397e332619cd980c347b38994e7f35994edf8ca75f4e27d337af6f03a31714c970c735b2c42c3172c775a91e3c5fe2699ac939c83746b9e23c4296e1baf73d936262546a080111f72d04bb83385fe56064e04e698a9a70202220337a2d0808d495a1a4ef45cd7aa08e79793b586b0ee7c36d5c397b07c60d539a3095a1}
\pessHexLine{da6b386aa2156e1380a724cb35bd03ff562cc44b9eb7a2929b5ffec4d215972235d63a21df481ac6ec3d20300e5892e935381f1c9f49a6293ef9830786e42baa41610cb88cf9226551e9a06484783358630f5a52a0f835d53e1929e016bed81f5fd93b4e119c3e39f108fcd97413086c0b409f5e26bf85a38204f9219621733721a30f39d8ea1d5d8b5c072105317908901859151927423b15ecf881318d1f68}
\pessHexLine{e1d4454e4e8194e1ebf16fffb208ae04b9b268750c23854a70081d09dd127d86c8e7df83450fa483e0ba24d82514196d19a071369ee93b95d52ced7eb174cb876f34cb402de40e95acf23b65c8c167f6006e4996525d6d6aa99279273d2991cb702f4519be475429a009775c3b52c1e5ca802ff8ec6cdb0d1f9f3cfef8577bce89a336448501c3132e04a8e4d4290f1e0dcb9c722ea414f72d00b2e0ab9e7efc}
\pessHexLine{e91f0582871e0c710da4888c8cbf6119861bab80fd38e924b7a3e50b2b56a677845a4384499b4f59dc5c9e90a90f56b7379c5ab6bd42481b4b4fc85750b58ca6e40f061560caff91f861a42c148ecf5a290ac63b7cc33c35387eecafa46706196bc2169096f275471a47dd9030616634cf53c8a79098c8e9af0128218f58c92c79fcf3dfedc500e00a721607e0571f45d980aa093b5b586d6875676b0c8c52fb}
\pessHexLine{9ae30543d90043d5e31930d9846ddb7ddb916bd83983c2571f030303563f0a0a6b6ec3602b6a59349435ecac2c7847b6bc3bd9d03910fcbdf9d95e9c183e6abff82e83d56f32c9acfe838925403500516650fac1996908861e811ca66baa987071681a1c3739364adc955b83db5193c149eb9dbe83f626e7d6064b0a952b7ce9e6f818ee12095b506c6926e4f2010a5e6d2b6de86a6ce3e06a7dd7d0940d02f0}
\pessHexLine{7284071fd9221d05e550dd13a88331c594a5f3b90932058e3615d0e58975531db618ade0dd08ad0dddfa5bfaf7bbd24dcc74adb90275b716e0fdb487c276d4e201250564242cdb68e4a4aa40aaf6bab4c410a60c4913512ab9aaaa61884c43513c6a788aa35ae60520857f4af903e8466bd2faf63bd2b01fcb1bb7aed41eb2a8af0c8500b74d3976a2776bf383097df8f818e7391a5087edb9047049c0a3eb51}
\pessHexLine{6dd634712e5e1b27b0fe0f9e77bde909b59ae240bed05d2f0c0075e12d1dfeea9ae722f2775711dfe41a35d05b42d4ad3eb49a30316cc9dbfcaaa6c98d86f9b4ce65ab6bbd94075a66bf4316c0f0172dde77689eed8961d33d871df35f70625b0918575e72e38ecbefac5b2e43f73f6f7c87eb406021b14475ec806ef120e7500a2ea86dd6c9ccf9378e96dc542e5776bae3f8a87a0c97be9a53b66a24b5318e}
\pessHexLine{ea77f07238d5f4f0d90e2ebe777e827ac0feff8a1cd7ebc3174b876a0d0648de460fb5e291907750260492a68b520bc04fe5d64613320f219cc2b77fff93c87bf2097479bec1c6cc3c392665fd62becf549edceefd5481c1567dcc2a616a5cbbe288864b92521c4103fb800b0088c68f79aa2da8f45232564c4bc3627c4cca29abbee7d04cf462c7d29f19a2fb24088b9db90873b567035300b078f64a8838b0}
\pessHexLine{fc58b2035345cb74664abe20a32eba35ec0c999cb4e0b13af05549ac19b9bea81fc3e7a092051a310853a1f756d8e9960404f1908203b25831f2daaf71d4add78d866bcb015b145bebb9799241888ad7e453bb75c6cd9a0142ebac24346ee10a5b9edb4dd2a39eb9e1ccfcedce8eb632986155700cb63a1e6f77c7dbd4fad3493bc9aec45bf7acdbcdb6071384d10529ec1183f615994b9118c7de726920bd60}
\pessHexLine{52d5b70f2ac1fd91dde6f4fbb8396a7f172f12c4ae6e08510e72d9862f3ed7d12cc96e6f7bb507a80dcd0322fb7d1e6bae98a5fbff0aea5117aa15931cd2d6e664eca9c47ddcc03f2a7012e5d26c93a068c7714ee10335f8dbb3ac1728bb3773e512ce0aec98a01ff98e5b7bc2cf01fded31555dbd077286270ee9718f8e615baf9bf49ff61cc769a10d16fbfc72fe323dbcbf4c5fc25fa6357fe9dbb4626df0}
\pessHexLine{8c552396cc64e4de3538078320bd9b8c85dd7b00bf7f636a191abe0734f79b7e6aef3d201845e30d166ad76c014241a624a3c6e2c3ae31ace02d2207c8845548bb96dbf672c41e7edab34975ecedb055abe9a4b655337486a9d3e4a267c06207050409cd5a1164d36bb9a338dd75dd09973e4aec68bb35d77aac6b7dd090b31a958e45dfccaf8f70474f80d9c7d63349ba379b83dcf119ebcd83f96b8ddbdd36}
\pessHexLine{62c3fd756f315fcea11b5277aeab5abdfa304bcbd670d0b3b3aae9bb6567d517136a8ff7c60317449f30dad31be55d95bc6fe418bcd66c0b1f1b9a7ea9f8d1eb5c650c29db40c38ba967edc4b07cd34d530ef2e26b9a6e06c4dd04cbbc10361792cc7309c5b02cb62e781cc36541d74eccc5a7bdcbe0e1f1674091e3225358cd550d7b7d1968e0f4f89963f52a426d557343d9f0bb5c62b804079a80fb75a465}
\pessHexLine{31877b885a52c9a2496cd05cc02e46db2ea9edbf8c3f5964523384629a87d895e11b857d0d573d3fec3b4b1c14ff37e1b96d804179a1d53d9a0ba8b66470d8dd5399143c3b4c6a6c1a5c5b32ebf18c2a23ff6ceed1d9ef0ce3a4cb437695e4506e52e45233775f314831b65f23665a0b9a8060acf02d79f3a670b1ac113262720cc4e09c14dfde8de91d4385c015e8dfb886deb688de269b0c709e225b1f6c58}
\pessHexLine{d10aeb9dd3ef2ec3bf46eaed9c0b18cec65b29606c7739c0e18c66194b23db62f7353be3ceb2c73ebbeb24cf48601fed79a5614c8697104e282bd08c2a25c2db2a36c71c421c006a230ad358321aad719db36ae0087586eba018b15cccc42c60cb45d7b0581db37471d0d9583bdcdc317bc1a91afc1690c22ddce38f7f699a4fcc1b4a9f6d4e66f1917eb72b474f9f36f6139630d80b6c67fee97dddfe3f504b}
\pessHexLine{030414000000080000002100e4bf08550c0600001a15000045000000757073747265616d2f5175616e74756d416c672f5072696d6974697665732f4d41552f4164646974696f6e2f4852532f4272696467652f5265736f75726365732e6c65616ecd58db6e1b37107ddfaf98a20f95126b6d2ba9d1387500db751b03699a382e5a2048159a4b4944b9e486e4fa12f407fa1ffdb27e490fb937dd2cdba9d1460f}
\pessHexLine{beec92c3333367ce0cb539480e4d7165e564eaa9c7fb34dc1aeed0eb32132f042b52da578ae24b47563861cf459626274209e64446a5ce84a5fd82f1a9a061ba454a72a19d20e628138e5b7986555293c7fbb154825e1c1f1ebd7c739426fba59f1aeb76dbb3e854b03c196c26496eb2528924917961ac270608af4ba67d99efab49facaca5c7a792e5cfae3fecfe97e96e13fa3d3e7276fd2032bb389c01233}
\pessHexLine{b13076770387ccdaabf44438535a2edca75830da5ba314e27460ac3517223bd6dc8a5c683f6338d91c7c917c492fa4179629d22c980b21aede9319c79859c14bebc22bd8a6b3e85e929c86681a9b970a71e6a6d43e2e66dc97b0e5e4251e02b8c6915454b170291d6b2a98f592639b0d1b12de62458e6a8cc27ee560bcb48353331e1b2549c1072bf58464e08067528b6c832c83856086e9c48a42310e2b6757}
\pessHexLine{1148269d87414fa6f088d447bc117892332f1a32547e266fe1d6f6ce068015c2a65e5cee0eb79f0c86c39d8de1e3afdfa5741a63e04ae5038033b89a0518ef1f3da1077421333f7d4fe21cb05d02037580c86862c48554d8b43956c6587285923e8df4d22c170e9415b3295dcc2396191da2587a7606de3ac1c3ab90b74144e55003dcc3b329aa6380483a0f638333e9eb8c70a6b5f1242eb9c0aae0b32ef333}
\pessHexLine{80446a0be3e249c80a102991e78ca6d63d87a9c3dad2613032c2c9bdc6766d77975e32dfa7dd84f0992eeea085d57ffff957b36f0fe9c126a9b332fa523fbf907e8ac77fd047610ded3d037ff282de2e597e1717b992f37aa39c627544011c0c149d06e7773bc0c8a7f30732e84adcf090b6fbfdd41be08fb8b65b4cd58743531caddb4ddf3e7d0661e13213f5ae08d66875750de2f031b998b02e73aaaeb9d5}
\pessHexLine{ec872b8e003037ced3f09b9a5d14d8e5999d084ff0723e6d5dc92f55fc286e1ff1369991b3f339ecf1ebf7d74a5651bd9f466b8740967266b3184440ac2ba18da6bd40306e0d2b4469264210fc4165ae2c6249c59a83cc4384321a5b93cf6a0d0f7a89883a0fd5684a221641ad4f0b910acbd7c7a4a3fb2e7d0fb1e80de9b7dafd2e60c1cc5c685ad6ac8cd1f6d6528c5613f69ca996765bd7517581a6737be6}
\pessHexLine{09da2462d1eb107288219fd6a0da12dc6aea2ffeb7ddd51787cc4ec4ad906ecdb13ed8d1a89de192ad478849ef7afd0827504f5765f7906e58a8b1a6ad63c2690fe2a937e09dddd293636cd94308402f8d5f42618e088600625081586faedfe53ae21ef6e7c40984bc08844022af93da55becf0b1ce3bfdfc9886e642ab49f911cbb48909972fb9526e88ae8f71c8dbe12b2ba43fa0b335f656d4f5fe81a27cd}
\pessHexLine{8c504d3fa3cb8a64b7a92bb4f65f6a06ce165833a6bc3246a5b5310c654205bfd30f55d784524c8c0573f31fe0415abd4f455ef82b9c9606b72875e8c04abc2e5168fd36d93d3b8ff8c64aa6bda4e3d5bf06d7e1580b724e647a0b915a8972417f17f352cd785572366eea1b979d52443da8ba1728d1b62a7429087360499c402e0c681928a2eab70efa0d368569f0f0e54fa7550b0b4b971bd822528ec1e533}
\pessHexLine{225180731fecd9017b420066d046655cc5a9eeb87bc1fcff92a9cb67c3a77a64c22434f2b6141b21bd29faf50802b330101c9d0b884f7319c0f02d35067fe967a7817845989da3c8d8a531613de77c75c06744bb1ad17de9566fb89a7e5b4d1f9e7d5e35bcf6e4c7abd70c43535cc35dba37d73f85c2fd7be5f01c3fe665f18029a6c3f5336281f24d992d849e25206e8282b5f7c36aa6f586708d9c99efa5c6}
\pessHexLine{6def66755c37beb603fd6de97a674e75536d7707be29d00ba36735cb74b55a0d3377b9c52c50b1df1aad2695dae0ca61ff3ae2b4261c385a19781387a6b86e149ec6bfbad9bdc93a16f7dad59ce1662ffd5573631aa6dbc9c20d101256b3a2a6830c57172b997a4a1254283586ca4c14c0285034cac5a7d18feae6bb9e1e71e7487c18d5ccfaaff8c15489dacd8ec2a9df45f4bd71a96914ae141093468a3e91}
\pessHexLine{700dc366efdbcbbe5761ac42b07143ed6c545f60ac27de92c15bb2b4331e49386be65d92089dc51f6bbf00fa07504b030414000000080000002100ea93d6c037100000884500003a000000757073747265616d2f5175616e74756d416c672f5072696d6974697665732f4d41552f4164646974696f6e2f4852532f43617272792e6c65616ecd5c5b6fe3c6157ee7af98a24020756546529bb4f0c6019ceda635}
\pessHexLine{e0dc7613ecc3c2a147e448e296229921655b690af42948de8abef4317d28d0f617f4bdfd27fb4b7ace992139331a4af265d37ab1b645ceed7ce77e66c66f1f054f8a7223d3c5b2668378c8a6e3e9bbecb37522ce052f43769a658c5e564c8a4ac82b9184c13391095e8984adf34448765af27829d8341cb32c8d455e09c62b96882a96e90c5aa539abe1fd3ccd043b3f7bf2f4e3e74fc3e0745d2f0b591db773}
\pessHexLine{b1cf055f05476f07c1aa48d6990882745516b2661c96f0d99ae7f57a759a2dc24f65ba4aebf44a54e147a75f84a749029f8a3cfcedb3e7e1132ee5267c5e8bb2a7f393021ee722afabf0691e170950f3415aff86d730da0769cee5e69ccf4446efd27c11046f1ffd24f82983b1598c63b3ebb45e6a6a6455b32495f586cdd29a890c9695c34049107c584820ba5cd7d03c81f697d7ecfd1336bd1c41cfb48257}
\pessHexLine{b59039cff490f471ce63c1e222af799a57d0e1520d10c0d0d508073882fe6c5648595c03a4ea31cf1306d4b09b421e15eb1a278417c74cdcf0b8ce36ec728afd2697b00c605e187c0eeb569c96629156302dabea025e1145d6e00c5028aee9793772c85e203d55f0b590453bbb14b868f81566ac97bc363ac028559a081a86e809035a4451d680d6d7309782b1aaf9029eae70e2cb4534be0c1936cb78fb6e5d}
\pessHexLine{e955eac191a200d01748a842428a2b212be05ab3141800e891ac94629edea0fc2a62b1dd8615d040b25705c01f2866c58d70b097c0f0c9bb2356f252c8b01637c7935ffdf2683a7e6734fdf9f468fa8b772e688195e878d9a0471c635c0a9617207e5a3aa181b8d12d791ea71990c68ab996247c0a94ac61f55702fbc0a4a409395f89aa44d13064d8957a6856e4b8f675cd67a062156002af82e08acb949efc}
\pessHexLine{5ee457a92cf215d276cc3e913ccec44720fd59285665bd09cf908a1219893dff1004452972a635041424440d795e8a58bde8d1942376a684be90097104a98385cdd21ca54a03f476c341683552fa94176049d668504a042c5f840ca8e7b319b094914e3fd3f25ab18152a963f631af87ecf8847d08b23798b22f95ae0dd97ffed23dd28d4177d82336190ed52a51b496a006200f4a1d8e68c528afa929648fb5}
\pessHexLine{a42829d2af1b32688989982b256e607097e7838a0d1c92f4c28f4f0206b25a246c0022719600b3d27ad3bcb59ef9e93acdb5d581a58ee0d744dca086c962a59441903aa58b3c9da73188935269930ce21ff0db216380b41f13accd5a0de100b76141e092732ee66acc5b53c5e0cb6c81a3a8368317a0faa004a0ce5598a5759d89a77992f21c9f235d2d260e871197385bd3423be5334d9c89c78b42fe6e271c}
\pessHexLine{ee92d9312dfa70709ee1ea1e0e1da7d1e138a14e889b12fc378c62f8139e5df30d98cc1b90d5ca048f37ac405f60a3f60975ddc6ed50a1b1a05723bcfee11f2d65233603ebbd120bfefa877f064126562bce96b27a624a70b410fba57800bea516f0ac472115c4b666a82111b910a750239ca89fe124bce219f88b8a9aa238c1673452b30dd2b5e439b8324f533591c92be87b860a7c080769921316c128f29a}
\pessHexLine{bdf40d13b93d2f5ce034debb71f3cbe0e128da4ced01717a3888d3ff3988a54caf70f10a4c32bf512e2265871d1c53f6ca91bf658eb8a5ecf5f77f65af760a5c3a0c31e4a196de06af74830627084c20465bc26f4b0e41c552630821e6429eca052e83485e769836cc9dc0ff54e3613e7b45cf40f17130e8c6cb12e22ca0a1fd1d078538073e937ebaf08011fe1da2833ffbc1d9b2a9bb60b2256a1b25fbfd83}
\pessHexLine{81f4c859a589da909dd00277b67ca55ade03cc56d6fc68da82f66ab7bf3a50e4de10983e893b14360d4d177c9645459131a378123c858efe551a7149511124627c8ed94f93b4a107d27987e9c83ea5ae67a62e53ff1666045c3d7904cb7cfdfddf6ca3770b77e7600ffeae1977e2f83b24f5b9490cbb9669adb32395512ae2da585037c4b1bc04be3004e84dd1b7e5ce69580f69e7408bc490ac4d11154d8a8d}
\pessHexLine{213b57c1b895abaef806f2a71566a175b158649085ad2124ca8c080f121e9eafcbc75410689151899a4e0c13142bc1e3a592151f52ae9a816c43dbbc758f5d1ad26a9605e8eb6fffecc3939e9f83db64034fcee5c7167def376c3c624b76f23e4dc5d88c57829c301534fc5a0dd08f2dd887ba7363054ca1575dc60c4d882b30ddbb6e00c7ffa92611fc1bcc368d7d105f3d5606c26b1bf06d95ae4ae405164b}
\pessHexLine{86bed1afbbf961f061ff1b8334cd292bb6180f7b5e4c14ba860a1a2843d85ef20520bc05f53674837688a105941f4cd578d03067d88b7adfb0f741c872ce16e7da36ace3a1f16c8fb5b7da6abbaf967fd2016c58f4e64b43b087852d1253072d4d42aba15bd876798f5525aa0b5d4812da8caaf256932f562213710db642e747caded8b6824cd4ffafc1884094d9cb0b57c2e9f12d0074e311855f94a415d5d4}
\pessHexLine{6e41b987ee7ecf332866aa0c7d403aa9475e2a6b74cc5e7ff747e62481a336c1c0393a7904800353577df95f1b1d354ba227cda4a447ee9c4efce59bdd9dd99333f54cac25086744f334a2eff0f1bbfd6c55120583ffba615f0b330dd2c578c99aaa8bba1f96ef4890a822dc9a486512b0800c1d35fc5b8e8764096dfdd0ea859539bbdbe4906e0572187a11ece3ad46ca70112d4bfc6ef5c598e078a7f54037}
\pessHexLine{177e58486c39f0c1346c21d2868e63c17a198f6160bfef61ef3d7ebf6d36e96b36c166865524dff8d258e9c8f1faa3add075e4c67a23633c66327d840bc66fe8f0807b23c58d11a17ba17bd1e602199f704e8044e97c1ee95f576215c20209510bec6f58b58e632d35e9d21515500d8be5adeadb1162eb0be0a1e54a1a23d12930fc7fdc582a732630535769b1ae3a61f107a3bd5359d378a7b044b13f92df41}
\pessHexLine{cce4805994d78279004dc32ab7a3ced739199e257e03d3beecf2012bc2d86a47cb769a6dcf8c1b8330f94e3990baedc3e8a01df4686d3444f9567ad9a76f463cb15ff33c91e07dd56f847c1a7562aa746fd4817e1f35dcedb123da1391fedad583b9efed22ec32ab8dd660f01aa7786f87166c41dcefcd6d3fa72a300e40f0fcdfffd252ac760f97f483a6513dec0428d80e9977653e411bf66ecf14051dd3bd}
\pessHexLine{c13ce24a4d8761b559ad0ee4b5af76f40658edaf1b9b8cff1198be1d48dd89e726277c8c50ad66e921e262e65c77171687d564293a4eeb44e50d317937b3cc4ce80e1ceb4990970ee3944df707a4a6d9365673e186246d3ca218bb4b5df6e5458d65eff5fcdb1eff3d8faf77b84a1444739e41623ae06c867bcb45910df5cf5057fee0856a7382adde7a8bcd860e4edc083c67f4bb9c672a197e8ac5afaef0a6}
\pessHexLine{33629e24151df4a0298ef0908a2cb2accb81e7595a62de8cf534e5ef9b62dd193c693366297882a19114712113ab5e89ab5299f488e5987dab4754b46b7765edfd2ac5c788ab6ce44d99b083b6b6e059a992f1fd166ad86c763531d11cd7a0cf1e9d4a90de95a8d338cc797d9a2434adb96168052d56b00268e687d5972076428e99919343c17eb5d56434c22e50e2ee3c08d88bbf2b24f7ad7b21eaa06fd187}
\pessHexLine{4dd5e07ec8549a555f7ed9cef920ac1a0eef964e23bd208a07913dde96b47b4bdbd496b11d72366e644c2f418b8769b3d55742d6998e6bd991f5de20faa21d03776bc1287cd064c11102d4bd3666f09d113083f17dd08c4c23dccc401049e062d1a439e0f471526ed26528c3a8e5e088a54924beba606b3ab5460ceec620ba6c5a8ce4e53e6cf4e535461911508990791158eef9c521b97ba912de9df9c41dbc}
\pessHexLine{e6748fd754c942dbba2f17dfbdba1fd3a5f7d52106560a3f0ca7c14ef520f9a78a7933c89ded849d533fb4c51898e518d747edb01f4ea6ef78abdb1a7fb3da6179ad3ecf75abc1de9c45fbd4aa2e9059a31d19f39f563e2de6ce105d0de1f5b77f5251e24d21235e55453cea3ea39aeb8f64d92278f846eca7b1bc79b6cb7caa18dcb1874ab8d12d1f9fb41cc32544c53c327287c02f5efbf7836e2996ad6d21}
\pessHexLine{31b0917f78b36dab8da357b731e823c2f04205fc1f7150c9158745b4a7d131422fe6107c03ed223972506bce338fe88c201e3ca841a501753c0eceb8043e484e67daa1d98e83959fdc2d29dd138e7b9fab430860c71211e359f46e548af44dc01f5990ab39d1666981e8ce35aa09fd214eb7af0842bc6e71cdd0bed029f6bc60552c790db9d6dcbe2850a9b80f1e42ba1506a735cbb85c4036a4dfd6cd99789d}
\pessHexLine{99e9831fcd3178467c700ec9dbb8abddea630778dcfb718f513779f943ec3282af6c59db060fc0919e8d11cb4dbc0c633c48efd4ed266aefdee6ca646b9f7b427bdc176696a297d49c329afa96e639f1417ad6b6d4f6a0351eecd12327f7f2ec01ef1e6218ea6d67253f785105efcb7449329de3a6232b4aaccae61e0c89967b5aa55848bebafdeef317a0b7a0bf4f5219af01d1d36c51909d42a6872bbc31c0}
\pessHexLine{d49581268dfa6c0dba7dce37207161ccf3222753e2158d50ffa80b7d99a13d058d6b5572e61f2e1aea59f5c04a8a6dd3d49cf76e8ff7e00584f698507bb5c33ef1a3ef1fb4f7455a1388c55b7d94485d4521d5a6fb13ea08b43e6fa556d54d48ca978b23ba2c40175eb62b17ca933fb0e9a3464e1ce385a93d6c6bda61c7cadb818d72bc0a1a78b6cf8541461329531bd5d7455416d75126f4f294a94dabf3ba}
\pessHexLine{d37dfc04af576410d542da3478ece61a581192808269cbc7fbec3810ab6a6276a8a6a30c224cd5cc3b0f6e8033d2b3365644c52e60d4b6d6467de8a8aab9bcc9fee5d9a598ed83e4632ce4f59d60b289c2c563b4a75673e1106b1611235dc9f612ac496993dc3dbb66632b04314aae7a4faccb78f1373366341c0bda79bcba37f21ee6c75539a6bb63404b81335fc4cb52e4a0e6036fd9d038fc74889157c943}
\pessHexLine{38b908ac385d49fd5a5fc11291da98ede085e17796e4f7f8056b368bab5ddd9698cb576596d6649a4a7d57d388c8545dbd3188474ac5e302526091c7c267a6a4e059fab5a8eeeb45c267ed40de43a203cb65b9e6cab8ba661d8bf15a2e7de2b4593989006d9e3c2793bbc7bb1847a1fda673609bf05d4bed2ed5e4359ed649bb9b7169e5f89f829cc7060f72a4d511e8d55a7928999294fa79a3ee32de71b3f6}
\pessHexLine{2e65ed1dde0474a2bb02d31a244b3d9a8c689dcf8b2c319d0f3cac50709dad08ba79b775bbb2b985d70188a910ea38e00c4e5c5fa9d40a4650ee84af1df7b608faf63687c33780acff364ce3320eb9319309e334d7f149cf796cddcb3da2a25c1b39b59e24c87f18cd704b0fb3d5a90a2b2f9b492e9a03c2d6a6b95523f065c0c53cc2d5c1427ac8e99042a29bd45e8ddb9e133fee68a5eb52b7e067cb396b04}
\pessHexLine{b792e4559d1ee5d1ea13d8b59366a7040bc914b09825e966ee91eff6575b8e6ec8ed6c997bf8151411b2feeeb6a0793ff01af3665d068039e9a2bc4f15554fdfb5b387b1627ea1bd33db063b066cb68b6e5f6918dec1681a31d9ade76bc3b57dc57fb796d1fdad82b46affcc407bbb7fe437d8cd5f2aa095fb64a01bd5b9306ab0d09b4c7aaf0b0dd5013abda778b71cb5da00f6abb3e4c608cee9ac95a412ff}
\pessHexLine{a067d6a1933435d4dc8d84ce1eecbc7b36ec1fc2328e76a9b53315d425e8f69ce8f38571cac58b5fd441d48b86121ffc6b1860acd5f5734809cdeb37ea2f04e4b114b53084ab88e3759982783b7fc1c2233b3425da754c36335782686bdf7360653743a6ec67c6d534e7e6693f13ac6edddd34084ee8dbcebfe1f05f504b030414000000080000002100c92dc49e5d0900009221000041000000757073747265}
\pessHexLine{616d2f5175616e74756d416c672f5072696d6974697665732f4d41552f4164646974696f6e2f4852532f43617272792f4272696467652e6c65616eed59cb8e1bc715ddf757dc200840469c96c4385a8c4c03a3c9241130b2f532bc1024a2d85d242b6e76b5aaab49d18200af02afb3c9d2cb245f907df227fa929c5bd56ff6502365e07811c192d9d5b76eddc7b9afeadb27c1b9cef646add69646d198a677a6}
\pessHexLine{f7e84911cb4b29b290ce9284dccb9c8ccca5d9ca380c9eca448a5cc654a4b134749689682d691adea1444532cd25899c629947462d40a552b278bf5489a4cb87e7175f3ebb0883b3c2aeb5c94febb3e8b9149be0e476106c745c243208d426d3c69280084f0a91da627396acc2c7466d94555b99878fcebe0ecfe2184f3a0dfff8f45978ae536b749240c807da18bd93f1c33432722353fb29ec8431fb20b87d}
\pessHexLine{f28be09784055a1815af24b4119622914632c99d6a45fa6daa7729c5cad83d455e8a20788e57b97a43f28d8c0a0b4b2c121d7d9b9330b2224a9c7d4a1127edd5486fb2c42f07110b32b96acfc1cb666b480fb45d37d479608a9496daec84894382bdbcba2201cd569a1cbfe1e88d863de0c14cc2c15093b477a14a410d5aa767b050965ec02c77ef4d28139934a1956f4ea7d3cf4ea6d37b93e96fa627d3cf7e}
\pessHexLine{fb32643ba89c00992565c671665e2ca4cedde9a49724225b80f34a580914e5c09be68341a98ca74dd98920c3869cd6622b6921654a32b762811d6b389d1e5a8a350e48b573b48e989d912b308472a40d9099171b1900ccba301148f322cb12e54c5a296c933d8b0480e6a53021b12f0ddc08136d9df7726b0a274cb029724bb955091b11d2a4b091958d922c78ad1329fc0fdbe110d0e46b6021a644ec756143}
\pessHexLine{87fe546c648e88926d94f6a10932b000f38295071fe94509b6c228b7f256a65b6574ca5ea753faca8828918f742c93506e32bb0f1fa63049062904ef7c17041acad305b8c6327ea06cf80728f12c931107c009fd9e7d2fdbb8c3cfa48855ba2a4340bd2e2439deb4d38c2e6813cb65b3e51bacd2db14d27c29ec3b1a31151ec09946537a45e978dc7da4d35940f4fec7bf3bd2700b7cdca2bb63fa15b9f713e6}
\pessHexLine{13225bcc134b731af193dde979a677f80b108cdffff80f2ffd791d11640b937a0482b60a855684e0a7d52400ac37005b19e689339253096c3682d626af33cbbc89b779cd8746a5a2e32b148566d4b3cda861e49fbbaf990d76cea847e6d9cf68b1074f0134eff9a850beb1787681b2ae4820f67967f31cd140a9635113a7d8798c78482c6c8ed62245721c5d4b8b0367d2cc196434a09b23c6dbc57e1ea1ec20}
\pessHexLine{f81386741b13f4b9e702aa7ffdb354835f9d0e9eee76cdba0ca06f8526f97aae978c299ce384f2fcf20d978e53fa28fd2ac1bc7f486fe44a389e66472f0e0f7467bc74041569adcfcea048f6d49e75b83bbad35231955fdafbad03af69943b25af1ce5925e74e8265e86972d76cbe2134c323b6212c7b109ec5c26cbb6395c303ff34933971b4eb5111a0b99c4e824b2aa43a10495df502cac80cce85ec80ab3}
\pessHexLine{92d60932416cc7dd4aede25a2c16466ee9812bf14feb9231bad43b68f87c9f49443233fb46c528a9656c430747f1efbf36e15d132158b1fe40732fe0b3d061fd26b1c439ae2b519c91518a11bf8bb27ba105978ba6d84143ab8d6c92abef48ea54f4ccca8cde3622bfa3b73d91dff930439942363f3d5097b736f27f88c02768b524c72e9c725a85113cf7f06e7877d2cb70d58be97852ed1913ba28e99f06cc}
\pessHexLine{543525ae1e4bef4d76e37df7e8ddc88d083a8cdaff3deb3449ece7679e5ee05ccf3edcf095e9965b0ae0a5b105fa0834059312295c9d1db47c5d73f02ac185577d3b31df6b9808e1ee243875dabefff35f1cc4c7376fb9ca50b52de8d52bdfeed686ba3bf636a923a08b124e30ae0f739b38f02b90b8e5264fb49202d0d433cc57cea63f1bab74c26bd9378807d91561d7c2520f65de8cd5c4d2f4ad55c3edfb}
\pessHexLine{20ee8b8481858cc0999d71c045a1eb99927db75172b8f28acda15596772d7998546fc2928e7a30fe477db4bbd31c3d552fbb09f5e88e7acff0315d4e4efa31ff4115ec80abe5c5ba9733beddf18b3b0503a117c67f80adaf6be86f27defadce9a20573f4de1d9fdfffa27c5e47b097e78f9dfcc289ee2bfc80949341bb4dfa5962d25160529a631d4d3edc1c4f067a4ba47a9d143c89bf6c8f31c793757bdcc1}
\pessHexLine{e0c2e90ed05029d079291632b9a85647c7f1f2cec3ffcc0fa188801337aafb71b433a902ffd5d4561d59678ba8013a0f4f79ab0f6a257aaad10d5168343071d59ceb39e11aa465b1a90fbc75ab7d263fb963f1a34b53ad36c4cdc8c437369c2745df2e3ccd0ea9fdd8e895119b9b53fc6ba41838f35c99a8407ec12c8ca266d71bdec11d2252929f67abf87d52200f5dfa791a394ba72a82e4b5ab76cedda1d5}
\pessHexLine{e570edad9679b1bd5cc31ce6e3f641a303575fadf0b8b1a74fa97eb0ac122ba2b02ce0e57a929ca8945382a7283b1f6550d221470b8cc7b3ec0df8c0ab8a8a19abc867dd8184bc6e8e39a5f73f7cefd315171699b9439af73e91cde8eacc58b26cc93bccb345d065da4bc25daea5ea830c5be97776d00f35266833fca852549ff451d0a9242ad1dda9183da1eaaae1f2baeb0a5ff48f6a149e8b8cefbab88cb4}
\pessHexLine{9272ebce91bcb978f8f2b81c2ce44d42ee49e3317fe1110da6ca163137abbe8be716a3cc29fd1b32be90c220c54deb9fb47236594bc3979057c39d03437d7723f9f6ff90bf02f283f9387c5a59be2ebfa3816a700ce0ad6bca6e0bd6477959e02a5f3b10637e5f19df6ddd7cd6f6161c48ac4740d658ad8591b66fd72de6d451bee9bfab7b0d4c2a4562ab99dfdf598252996a706975e9985e3af3f0b16029d9}
\pessHexLine{7d08e51f95de46c752d3d8cd25b3d68cf2fe87bf1df776b5715a6f9b728243f36b9609a6db6552dfeda211f457f2e822d1f9b15b235d709d15d17a38cd90dda9630925752ce78e8d57ef8612cb5247458e1d4fcbcf0fe1c5d6dd1587afcb76e4ea06a76e89aabd8fe1aad06bead97e64e88592cf3ed790bdaa2f53fa358daee25fcf3b2e415ebf616a64681f79ab6677e3e7359afe5407f6ec39fe402d2e9d33}
\pessHexLine{391818fc10d53a7bee787a20f235715e6cfcd223640685b21a29bb9f3800861b91d555dd2d30b15fe02adeba407dae2df7c45bf7b903d692b4347a5357e6fa73a5abc8133f79a61a892913c67f50f306e437a9ccf3ab03a925fe0dc551956f3e15eb70a089bb80aff785894c57d0b53d0cb5d69853f9d878982fad875c7be0443e7cce87bffc508fe69ce7cf19f61f17e193b830eea3147fa6857c6567554d6a}
\pessHexLine{d2f0c58ccfad47e6044736771cfed7fe1149016eb14b88bf732a8d96454a739a7dc19f897e6a8f1d88332f60f5ffce777872ff1cfdb2fb1f504b030414000000080000002100949b6ffa62120000066b000044000000757073747265616d2f5175616e74756d416c672f5072696d6974697665732f4d41552f4164646974696f6e2f4852532f43617272792f506c6163656d656e742e6c65616eed5d4b8fe3c6}
\pessHexLine{11bef35774908325ac86bb33017c187b1ccc8cd7ce026b67bd6b630f86cca5c496449b2265929a19c5f0298011df825c72f425401e7f20f7e49fcc2f4975f59b6cbea499dd75121b9647643faaebf15555bff4f0c8bbcc36bb3c5eae4a329a8fc9c9a39377c967db883ea5e1c627e74942f06541725ad0fc8a46bef79c26342c6844b669447372be09e72b4a4efc472489e7342d28090b12d1629ec7332815a7}
\pessHexLine{a484f78b38a1e4e993cbc79fbe78ec7be7db7295e5c5a9ea8b7c4ec3b577f4d0f3d659b44da8e7c5eb4d96972404123edb8669b95d9f274bff591eafe332bea285ffc9f917fe7914c1b72cf57ff3fc857f91c7d192fa4fc35db62df7a87f19e6f9ce7f99e5dfb4367199e5d4bf000ef85fa47119e6bbcb389f6fe3d27f968473baa669e93f4ecb3ca6456303f038857205149c671130f5222e3f0e4b20eab3ed}
\pessHexLine{2c2e15917b34f032cea922648ffa1f6d93440f049f35b4f2451927fe4771fa2cbb86ea293002981217fef96643d3c8f31e1efdc2fb25c1b6500380c564ce580c2a51c4117f08f5e66ca464056a46aeb31c2a7ebe32be9279969621d420af92ec9a1c91935750a9a4790ae4ecc82ccbf3ec1ad40cd85690459624fcdbce7b456fca3c7c055aba2dc47b9fb0a6390db32cda11e8bb20195750d63aeb7042584b51}
\pessHexLine{9c973b024ab0d996132f4c232ca37adbe47411df8081a484de6c40efe39294bb0d7b2379470ae04201d532b08822dbe673eacd33e800860c4c2565864dd29bb828e37489237e08443ce45d332a63302fd635d81b282ca1571408e7e3f158f123c120d92833bc90141b3a2fc332cbc997c0f2e3772764136e68ee97f4e6f4e457274727ef3e9afa686a69b8a6c586c9c7106bd52ca058064ab206468433b0e102}
\pessHexLine{5a87579e7715e6313ef98ea657719ea538ea53f2db3c9c27f41350abc4a7eb4db9f39f307901cb802aa8f9bde76df2f88ad11bd1051787d238a6be64c46481e2035147f4061afd342cc7fc7fe4f4cc23245e8857efa3e0809329af060a32260f44ed07bc1094a7094841553a6baf048f54152c7fc48b3d20c7634d7c42d7ebd0417e9087e9b27110d03021a3ebb85c01309e5a8378a088c19e60bc58d8c1a06a}
\pessHexLine{d3aa7e6d34ec8f636019b30802ba031612395a847705a87119c48b82bcffde07245bd365d863ac71fa3545030eb2d41cb231d8ef12ba28b91be18fbfe73c608f5f4a3e6019371b7869acaf8af3d6daca17a0db50b09579d8e9597b19ec498a42541063e9622a0165656458cc15cf4c263f3c3a222f10200436993041d7e04423f4a302318a5598c377375ef8040cbb6e56cfb2020dba2e223132c0710800581d}
\pessHexLine{f4080c90a0e4d8bf8ea372456e7ff8079612e566e868cd822ecd9395af571415accc3edaa6d216ceb0bddb9ffed6adddfe55984c38abd93ff935f972951717160d0176351545c2cd26d9355aa628446f00fd450f71f1b4bcfde9ef0c57d2afdf5192655fcb3c2386020b79ca3e801d3e90eab5f66ad988ad7dd8336f1afff43465e0f796f979bec43e8005bceb568bfc3086cf02c45c3498e2482251abb8a54e}
\pessHexLine{8c46188df060c89f87e007e23910d25cd12f33e149e0412ed073ec47922e722698dfd0b4784b06aa58b55fd50c11b4d6eda0a26363934829fe02e21e87afc2288733589810b015bca364eb09f90a792258ae6206e3b51a0980fc88dbef29b9c8b244b1fe00ce73fad0c286373363951f7fbb8daffc62b75e0b3d7094a718388aa14f386758e88c75b9bce4c8273c9a82c1dadce43236d869e1d2614c15519ff1}
\pessHexLine{5a68cc107e7b872a63a728bc7dda77c98849a96f335c74dad6a40c37791671f119a2e38c1c8f95109d10c4248f830d38770deb38c40accb462162f1fa7511ca68244cbe79b8c9046dfa58dccfb3c628e85fb61c07f054f8b38fdfc3ad32c16e9800406e6829a490b588d00107b4b99435a41ecceb20f561bfcd6a5459a6017235071081fc98a1b0958a76454a75730d366454eafd05ff020973dd7fe0c218d0f}
\pessHexLine{40b63c61c44d3ba4aa883b54b0b60752e55e9bc08f654e20a38abaf0fb102108d04293618df61c9057423830504f2ae26ea1b65df46228bcae7c6aab81a04f44170114e2e113d201457564848f79ac5a559dba422b8ed4755a93e35637ae6a1cf6efcbbd5afac79a31932c0ed7ac32efb16692424118cfe66151429a6c4b400413bd5409bd282a11efccd6a0f98a27915dba584d7e2cc31819883ecc4f0f182a}
\pessHexLine{093c19b2b6e83aa324c0381a09f106582d4fe19b15a6e671ee211eeba11e0c5de09d91a90819b20ace4c5514d300d4e577d034217ea0397bd4c56d9eb00c66774f37f3c675940442f71822152b56e8600974264667ca3298614086ceec22117df7e09a24ad9e3de68b64aa0c0965ec43b4c6323967805547d7718b89b8dcf7fdc16acdadf7b71e9cad7ae0ccfb0d59560af5b4aebb73efafc30e25b5c3a380b7}
\pessHexLine{d732ef51ba8759ee400e375bb123b0e25d4d7510d5cfcc3be3a89abd1be9b41944bd8ea49ad7ef17699959bf390b636182e8c98ebb40508d53fc4a706dd383ef0d4383f6086d1808b0d0c7ab5a555bc23de19d4adef2f69f86339ac841f933e0b39c87112e40c56c42c15d0b02427bc408e2341d0063b521d4270a4c66f5822229096d62c63a0c7c360e9d5b7623660d64f444e9593f5e37c05ca786f69fc6ae}
\pessHexLine{62d0b069a20ae2c920be9d9be6cc692f35d203aa83614b50835ad706604650ffe66605ef1caa44743a14a4ee3e2db87f2822a34782cfc7e3ffc38029fd370400d2949dfcb5c4b5a74d8f666cf5aba072f3045be184c2ad718a9d98bc15a14a2d7b198c02ccfa5d90df4be66f43c6f2ba8315e99b50a1cd07d60a9d1cc63a8ea284ee3d8ec688a5b1e7c1a112ce735555e37f3520faf9063ffdd4725fb4e46a6c}
\pessHexLine{c6431d7b8b828226745ebe4eb0748745956d8f92ac276a86e3c015ec8e364c31edbb32ebf5de1f30ae16313659e842d58d0b03bc85d6d53ed36412d017db145a56a052553d0932fb46b0fdb74de8e5a6511ffac58e902b14e36c17f080018b5eea7d8ca7d5e91f28fcaf7f8255946227a59e56601cb151a6d218dfd723209cd77e22dcbddc0cd8bcc8217b3b93bc6506ad9b033358d25236d78f67063435c489}
\pessHexLine{bcd3a1331a7a75cf8d443835f5a59bc68963db528d911341d854cce926736f5f9ddf6b838eb9b07970b73d996fd5e819bfd9fe6b2c975ee57eae4a391807d8b25ef83dfb608f81a9ead8dbb8d685a1a7e21d73d5a321935f9c2fb5d1c8dd694e0014d390fd86203a30e91bb228dbba5629da56d48f1ac9af00993102279ca9868d90ab2fe906163af5a3ae177d1ab535c1043c492300a9025eacd300bc670278}
\pessHexLine{b106c21d7cd71b76714dad79cba80947bd17e2f436830ec4962b7d8a22818012a52be3321b3c10b3ef6a6ec7e68f0bb0f781eccab8a72ab250607d306eee0fd80777ddc5fb1aee0dc0eb21885db74d4711720f38ee42720138ee39c26ebcae20b65e5dee0e5c6d02866c9130cd569268c504d5bdcfa3da7e8fa63eaa5bc3ee0a8def068f8de61cc8ac91168979691d12695e0bad6089c03979c4a4b693cb42e4}
\pessHexLine{aea6c352346454e5c9acf5b816996b2badc4e7e6599a8acd4a03ec0bff62a5b83162abad29eb921d5e48ef8213552acc1b84e21187713378767ababb704c87a70e77e78baae9834169c54dd999c57f97bbda4b22c39306ef75b89f46e7b3d70cb59d5198765b437fe792c13e69c55e8905e9893787624e37ee38c394f664a69ad058eceb9dd3fc9cfca89a440d67b39c5e716c62c79a559ae23804c7f4cf353b}
\pessHexLine{cc26ca5d598e7b910382b02711a04c0c048b89c1faf92146cac779b6dd34908263e300f19c2ee3a2a47981c9ad31b1eb5c91bffdf1f77246063765ebdaacecbfff5c9fdeb58fe61525a680679ef4e878089b6998b15cb0660f54df230c30e42c2bda37b6e21ffb27e2ec90fc7eecde3ec6fa60ef78b11376d0041f9d8cf134de9593b06b6883ab7eadc56e2a8cc1b0762a9de323ec9cade240fe7fa5ba97d69e}
\pessHexLine{f3dc993f666110c3078c7170931c231fec532463329e91272fd8eafb3ead32bab0558e6e56b36e1d1b70e6d3b20e3dab7d7fa73ff738f96905b59d71abcc0debe16f674ed87648da794cbae5e4e822ce0b761300c060d47676140787852fb26dca9662f04bbf01f2a26a803c6ec62e6563fc5bbfd64459bb393ca552b812493d2ae1fa5ac5aa47652d7a341537e886448413d12ea34a39ebdcb51844fbf176d3}
\pessHexLine{7282629b8ba3bbcd46b44df13e04ff8551b66e83c67a92d411ae213ca652e7c484c0f8535b601d67fb39168462f7699386936dc18c56b42f84aca60339e0dbbdd7bae55388ec028c940a8cd2e18eaedab6b9d7353c973e56d68227e4d78104beba0df5d1bf918b067688457fdb0f035cf3aa3627cf5aae9a707274326402b5c23137cfdcb95d1fbeb1bf6a4c722785c644e4d439348327472ead768dbbabce1b}
\pessHexLine{61caa88baab18b67edaad5eb1e0e331d12c9cedbb37f4aa2dc413b282bf3bc076df16edf4025221d0c1acd9d3a034ee28910d389cf72aaebcd6fcae1b376a3b77eef57659fa2dc680c1cc4ad32eab47baf4d587d367e79ce1dcfd5eeadde3b94ca3cf7e3dc06d6708a9e450c8179f94bc32d1e2275d827496cbc07a43505e8753e7be05e1cfb00f7c0cb0b789a34ae6ce371475c430ee5f6e14595f2d62af29a}
\pessHexLine{8c7ae66f44b93896710577f6c832b319bb294d94abaa3b16ce17099ff0ad99786b5eaf435bd6ad27e7b479a8591bda84f065a8794683451aacbf998a3d817a752a409fcb3fa79eb97e80c8a173fbc32f1dd1103e7c3eb4bf5ab52a55f32af9036beec4e11e0ca658b8c5a76055bca9d65eccbcb8b15bbd9b8a45221d47e7ea1bac7867d6be2a68e7898694ca4649d6c999d66ee74e2abc362f92eb1e6d1caf5d}
\pessHexLine{d8e52888c33ad39316567f788301763721b73ffc51d13ee9b5af775abda2894d6b8c9a766af6dc010824689924c03c339672ada03509cb889dad7cb2975ab44c9a5416e7f86e10a0d314baf49c8dcde3c0ce2a30d71180b7113beac592b1ecd288c1f5dadb60e56bdabcc70677d75bf6fa2421e67e1d173da636d09b79b28d70a4ae6ce9f6c7bf18cd217142d121f4f0131a648b20cdca6029b1da331738b933}
\pessHexLine{60dd4ef7235fbb54631823c7c271e5ccf20179950d07d3ea3ed1e7348cfa9ff036fd97306fc60da351bc92b0b62632ba4bdfd1c37b8cb5e51a5836722495fd9c246bad129cb3912255627bbb66e7b8b24663cf58abbb539b66dbc475b51771e9572ab4456103eff1e2aea3a92b3f5ba8182e807fdb423b116df3b8275b5cc4bd66088d1cb8ad98afee159cb44f5daa2a6cd5d0b3c3652bdd3048c04b29d96db9}
\pessHexLine{192837bc4ef4d5bd65bec519cf42e26696ea5b6cd98594783325d70d761b5fa1eea4e4e5716dea63777e838b9910f2a6f5890ba1014fa123e0a8160e6be9c586ce7b8b57c85758d6c76ae4b2e7b1bf0e374270f56e7045f029e696fd5600c7ba3d2b4f51aa6b481419c47ad2fc6737ef425400528c21c70339248c01c0d532830f30c992df935ce04dc165b65c26b4e0605c9ae2d3b784eed8855f28139e7a82}
\pessHexLine{a37a56114c00f9e46690740e4f4ceb16ae58cea8e172af69902651894fa44cd29f70adc02a2f70540b5c8772cc8d99db28223a675754cb77c237422574450f546f387f3cae2ce66997a2299d34038a923ae7fbf46d4ffe0c77df382636908903d927ad306e60eb8474e795a23167563969d5a4405ab1bec22cd884f36f68a4442003d0daed88ca6d37af3e3bde18fb99ec0c957cf5d5406d03a11c1b17337ad6}
\pessHexLine{44c41b21e7646c9cfc6bcef25906a6804d380f0167fc8a777ec3393823a66dc6bde6d902c10ce294adf24462874c3b8e41836959ec8164195e625ed8d799ab69b03e30c450dfed419028227a30e6a5dafc51af961cd70fd66188a93f6b3180ff267af992f999009c7487812aace2ac755b19be522636e5327f7c43e7db92dffa2f7d199724aa80b885df0c24263ae064be4d78301dafb8e28a6779b6ccc3f53e}
\pessHexLine{91857dac919c274b709ee56acd86e5af99fc09bfcfdeeb753a71efb389b5f0d30c3dd8e0b82b749faf0cc62691bd14b566925c2a3294e03fdea1430876952913870a41506c10f188bc8ebd53bfde5034da6790d330897fb75f10583981fa5c35d593e76aa2adae38ae80c2f87d033b95b8dfa862dcac099279e8cb309fe454dc995290516358d8c5211dba2a02e48f59a8dff2c09c5384a84a5926ea37380c7b}
\pessHexLine{6f8b5583cd6a57b00eea3fb960658d777abb73b1032eac9f44e65c1062aa4143e36e8db11523b66c43e249b993ee4053509f1031ba92b0cb1ad2bf4a225d6d297f09e59d42c13158339f474e281095b7d92e2fb88f670d8b225eb22d5ccf4523fe63f46223ff5b817fcdc83b26b73ffcc9926c3f0be61ee932c3f94731596b947695bbfdc35f87a104d40d932d501ce1783ea41b88dac560cfaae7cd1b3a6f6c}
\pessHexLine{402d466722ffce723e61ec76f5a27db92f5f7eebf029811abd8c299b43aa69adfb0a263b0633219d248a7e7b112ada6ca3d1c31f22828fd61fb8f90f504b030414000000080000002100021269f16c0900008b25000044000000757073747265616d2f5175616e74756d416c672f5072696d6974697665732f4d41552f4164646974696f6e2f4852532f43617272792f5265736f75726365732e6c65616ed55a}
\pessHexLine{5f6fe3c6117fe7a798a22f524fe2496a2f407df5018ee3b4019cebfd71900207575a912b9108b9cbdb252d2b69803e15c96b3e411e02e423f4bd1fc59fa433bb4b9aa478926ccbb8f61ecee6eeceecfcfbcdcceefae9d03b95d95ac5cb28875ed087c968f209bc2e427ece59e6c349928099d4a0b8e6ea8a87bef786279c691e422142aee0246341c461e28f2089032e3407a621e43a50f11c57c502729c5fc4}
\pessHexLine{0987f32f4ecf5ebe3df3bd93228fa4d247d55e70c159ea0d9f7a5e2ac322e19e17a79954393014e175c1445ea427c9d27fa5e234cee32baefd2f4fbef24fc210bfa4f0fff2e6ad7fca945a7bded3e16fbcdfc2799c73c512925b162ae01ae4c20822b31c597c8b92210d0496e60c75008d8a05394e44a8320452e81cf785799cd3478eea1439f1111c4e5ffef5029808215f49f81b2c194ef8de85d153e91c90}
\pessHexLine{72c9214243f0183755f02d5712a432c41772b19049fc1cf815576bd0c55cf3f705178ecc2332e4ebc3291a5a1419ea800b356e4df2277285fc32c517f1f50056c8de0c6b9672108c4c83d2162277f2a0fe4592c762090ba9d22241dea84cc095750b0bf202ad440aa0fb74ae07a09891388f98404fea224562cf6cc133a668a1b528708d96a4ef7768c9f12703c858c6959ff3eba3f11f9f0d27a36783c91f9e}
\pessHexLine{5dfa9ef7396a1e8bacc851de10059eade0c5314c66032303714d39ba0b66028e6105439c8239474d9d2ab4cc8b052e1128ec5c2a854608c933da07d2d2cc2d58606d3e5bcddc76b462806c6715916787c877e40b59e46e9d0f5f09f474c833143045c35b73f36b1e14141418fe316e4e46f24da00a145a67b4672d3edb4189cbd0da32c54dd83c211b0634e57932e302ce702ae4e1a7b8fb9fd1906f331e50fc}
\pessHexLine{0ee16591ced11e18b29ae78d50d4c05289decca4369ba0b6e3194aaa6481413b33f69af98002867c6122f9d4519fd214a2bc6476042f59deb73fe0e65f3fd14f0fe01f3082e3173032bf1a76f004c634b4c9ace255aeabb86314e81cf5a211c7a2dff773497b78998aaf4cc0f1346530c764325d719383befb8ce50c45ba5867fc7bf88e937d28768fe0d35830b53e67181667e5282dfe1ee504e851ac18d83a}
\pessHexLine{871ed56c0b259bbe5d1b2511ce2385bf8a15879b1f7f36a4e6ab4fd3b23d6d99da058e47448b2ab28d55a8f7088231092e65e2889c9247f0c62525ffec8a60dff3dfdb08c284bb940a219d5238f8980a79023e4fb37cdd2f5d841eb3dc7a643893f368b186b609484dd2854435c2f4fd946586166051080b7af4ab13abc78d30763b33891e43f8c3b1a309c6d681f0bb4a959e6f98f8819028d81398e05c6b4a}
\pessHexLine{a3e113febac0d8ede312c70bb98d2a6e2d8adce64754f418e66b240818253fd4e14fcf5f941f631cc7da305d4a9668d0582de05dd320832e78f946c98191a26b3a2bebcb008cc855bd7184ed519b712fe4375c58a61d1e1cb4060329158623fe7ad95042a67cc9dae8c894cc18d9e5c110b119110bc7552c0bbd1750e20ce70ddd6d94970c2ab8c47273510760325ad620ee02cd6d72aae1c696bc23ace9585a}
\pessHexLine{7b1d6ebb15fc71905639a106b76e7392c9c822a46ea58c91ffa1e8b35620267722af01ae4acd1676d5041c02ce93fd71ece4e80070879dff5f514c55fc6b630fec1d5c5f86eddc956d44996be0b0294b286f2f944cebfd582203d76b6853cb6d2e88943686796568cb84d0b33d952be775087d8ebd776f027fb75d57898d18dbf6eb6a7964c04b23e4ee9b1f7f718b1f0547c1adf4ae13aca4b53244fd3b0778}
\pessHexLine{898f0f7727fe15dab2572a39eed742ffc181dfa39525eb5e7dc7aa031ab9bea7bf07429053611a44c793da7bd38899f3c3f10bb76b68e02245b28677359b0ea0f6f105e5a7c6c8d7527d73e938a8952d972e88ca610bc30d535e1a197411044eae383ab430ed3a37c03d1a52d90d3a45333ce894d2aa9d66bbfbc2e43142df568e66e4df3fe2f1ec85a756cbcd050afdab35f0f6d334efdb637333340d122a16}
\pessHexLine{c260a272b9eb0eb6034e58b03dd9854cd16fd4a2835423074cb113940d1a4a8e0ba033e88892b1c01f3cd1dc6c8cea0cad3a3b50ded6067682bec38fce876a9178a507cb26dcd4d028c0c0ec96839ae44a008be760af6abaa392d694ba734dedaca735861faaac0354d4e69e560052c6a86b459d21e168ca323c57876e00c1d21ca015ee32a5b6a41ca904eaacb3970d078826e25c7aaedbfb9cdab532157e30}
\pessHexLine{6db9ac2a9ad8aad46b32d926562b4f6224fac4792af89484c3748aa975810d0a6a4e932c0ca7ba984f0326029ed4b9d84c4afdcb99b99fba75477985e6da199b9f32ecd35d1ba36ffb98c45dbf99eb92cd0e666a594cede5c05d53f34206d871df2f339719b9a47d85e2fb560ccbb66c52e452b17423571b9d4f259e431e250b7bcd5454cf801bfa3613d77eba1f3b254d761bdbec36fa5869fe6e1a3e50c756}
\pessHexLine{a2b70796ba04b552b24b90078af23f5ba8eae67055eade2873aa6f58aee595b2065619cf016f40171ff40b65e9a9419d4d1653fe7e4a49db0c7d4957db59120771bea614c6aff1fcd46cfb5ac78c1e355a1c4b141dcb1090a871f5d58d0d9309372eb0c593f2f69a5e00ca978321050f4aa7dd85a879f8906ac5544837ce9eab3461e3129f771df1a60488323d8aada9d12070d2df96d97ad63968ecbd9ad7ae}
\pessHexLine{1e105a89d1edba35351e2c75546142158e414158f5ea95ba554f5ab2b514b2b56dc78b0fd6476de309cb29f9d89dcccbc79e0e975d7f6c7fd5bbe107b8cd649103a6fda6f34c6b9216091a2b4d2fefefcb86b2c6a5178dd7bdfa435cec00c9e9d127e0c04a1c1bc79a67bc188757887c8f9e586261700ad82ee13c76904ce9f22133b08f725d01e072e6c70e83f280f1c010b8534d3a403d3a14c82bf56d50c8}
\pessHexLine{1ca3500641a1141701affc583dec518bea1e52f9b52d26a053962443573ba8e1ef7277ad2adda1852d6f04f66b33fd806ac723f49adb7abedf1f3801345b977bf53b878db03dba0d32fe948c4f7d45c4f0b81311f9cede624aa61ff72b227a643edaeffec790f6c62e885ab7ff5be8132e9679649533e0711ad2de9794eba2ad970cb6698aaa8b863afedc70192396ede5f3da19911ecd8761a198b9b5b4afe7}
\pessHexLine{1cb355a2ebf7d9eef1dc9e180d62ba0065574d2d9383238a25059a2f345dec67768b9ac35a96de1398fb06d4c6ded302edb63decec1382d9df5c2f509faa4148db803c77a2517cd999b259a1dfabc686fe50a5d3d494e0a6b77f1ce34c78f3c33fa1cbd2a3fea06598d1966c458dfdcd0fbf9606fd10d3f106d3f1ee14087b83dc2c5345904b855ffff937fd918892f5e7a7f2c0d099d147f59577a6bed5c4f3}
\pessHexLine{3876fef4dfd6bf13f92f504b0304140000000800000021004a5abfe7e4060000ea1600003f000000757073747265616d2f5175616e74756d416c672f5072696d6974697665732f4d41552f4164646974696f6e2f4852532f43617272792f537465702e6c65616ee558cd6edb4610bef329a628904a08453b069a164a1dc0718c26809b3f3b27c35156e44adc96e412bb4bcb4a1aa0a722bdf609fa6c7e92ceec}
\pessHexLine{2eff24d9961bf450d40742de9df9767ebe9d197267141cca72a9c43c35308887b0b7bbf7105e57093fe6ac8ce020cbc06e6a505c7375c1932878c333ce344fa02a12aee0a06471ca612fda854cc4bcd01c988684eb5889294a89020ceecf44c6e1f8f9e1d18b93a32838a84c2a951e3767c129677930da09825c2655c68340e4a55406189af0ba6285a9f2836c1e1d4a5c2e7861747454c43241839e08f32333}
\pessHexLine{5c47f43c29797c8dea5b23b2e80533a85030b58c0e943069ce8d88836067f455f0351ccb9865302730984965ed96a511b9f8808e3c7b73028950660931536a1904a7b89dc905d7064a2614c8193a5b5606a6020356694421042d2b15f36f34f00c910a66842c48f6fd7cb2fb7e1ca088e22034141283a410cc1d822021b022b118fe985816daa043b4091af310e3415c1044f0812b09683446074ee56c263311}
\pessHexLine{c1334c1ee60895e6680dd96616b2ded6c094ac3a27a8c07a86c7e4286a0d0dd17c84cc9656284e5931e7643cfd572a9ef0986b8da73636a327819c3aaec019c6ecc1c310c3537215197e397ef0fd77a3bddd6fcf2317be74594a84a2504d399a401ec65c39ca2c04928e0e63b1a97c6290631a730fa8bc04cab3e601064e14c20896890f3eba0aa64c0b3dba60594586ca5c202f7187154b48986156442a855e}
\pessHexLine{27647664b957b09c6be433eff2e6a783b7d1419208428ed0211443235d88a6486a8d59c0ad2090252fc0b31249d9f231b8604a58d98f4fe9ec319c2e4bfe093e721216c51c571c298f1986e1a85e25e14f44ce11bc6c68e838e21265f33af68e10812ca76ce0224087123ea340f04392b697040614e5146901b232448871c764a80d1a06807f83344b711f35228284ab3ffeb2aaf6bf216dcbd56d07ea043c46}
\pessHexLine{4a428dda9a14d61dcfea63977ffb9b884b5191321bc2d8221d63e661b021beadd530de47d18198f571904c059c4571214dcf75342d84e8d2ae9de3f5448a9c9d0fe1fe7d677907864cf328c65d1e588d23c58a0282a03763754d5a3ddb25fbd4d64b4ab34d302cb05261eaf8255e047f13f11a8fe8b6391e5099c0bb62245d9829de285788b42541c6f39c41aaf4939a09136d78f99f64c20097b0088cedd5a8}
\pessHexLine{8941de3872ac70fd8614c175470dc11db16fa10130717474e4023db0d6cfb97152c3be9514d17613eeddeb9e32f480e072ef1d9f65a2f4e29603debf7d982e513e65179c2c5ebcf419daefd6173c6942fa13399b50002758f9bda7d6f34c467a99e70d0ed97e57201b3e8c571f09e15d5a6e85b1face9ab48f8115345f01b0ca76bd933554881935886ec67e78f47865d5da83cb36ca6e8bccf4ac6c93d26ada}
\pessHexLine{78d484ec093856617781b33ea3c2866bee57e873daf1818acc096d75177dcd70eb2d9d6af536c361374b6113e8d0856bc3714dcc711a98856bc1a48783f1c8e7aec2bc52b264b69f32dfba3bcd1c471523e7736c5726c50181328199b41565a73b81342da6acd1ba7dc68d42087b2164a5b7aa317815c6ee9cb640d4004da511725d6843ad2949aca77c43bda9eb8bd3b5a3102e6dd17086db89b9be9421c7ea}
\pessHexLine{eed1277eadd13497cdc1a30091ffe8dc4a9bebb538a7dce8b81e6717d71bd3993ff11c17dc0c483f7aab9bce59c36b1b178dc238a6343366cc70a2cb6cd3aa8a5f0ab9287a83a39dd0ec3c578fa0edf0893d2d67a2a0cec7e3ca202a4d878fda79b4215e52bb6beb294db609bd1af4dadfab1e4b7d0ffc7fb0b4b6bc70ce5d7dfecd0ed3a11ba9af3e7ff6a9bffafd4fbad84f85fe598aa2661209d5104d80b6}
\pessHexLine{c6f01a16e4b6febda990dc7a155a725a036e69e02e271b3a78d39e81ecf01969dbc2bb77d05b1d34563bb71dda0d4d7eb342ddf5d7b7d68700ae9e17be79d70a93a66552d3ed86dd21b9e0b9c4f7a1da41605bac3af24d5b766816fbd891b103468d697b93ead0360ede3256ac9002d9b00675d749a7052b57a61d7bd85de16a37e51da69e6ee15e1b7bba938b7fdd6d4accfaf4e2051ba7c6b081d3ebe392ad}
\pessHexLine{285bf07c654ada706fdb5169c24a7c314efec5d9c95f8cb047edb04bcd46ba47b470952d612fd95f3675d527fa5c75ceaaedf4b3d81b7ec195a6f7fde63b0cac7d87c156686c2bb4dfa41cc5fc90b64845c603f7fa4728f4d98b3eaa28e816f1b8fd70062fa48718d98e630bb8a04f7c64c86adb74ddb2f25f3cf8c41938d8a253fe830ef565edc581f8b06cf7ca684123ef7953bc69e46946e02face3c36e27}
\pessHexLine{ba0ef4da37407735eb4c0b93e2daaf306324b9ffd85e3f0695654f73dfbc37934dd65875a32ad2f666d92b6c47aa3381f9a5cd73bfa51670b6657ba863d8962f1fca5955b81ca6f68946a79d9cc180b0a39ce7b5d9115a634587c3b041b9d637bc43585bece3c66f767f03504b030414000000080000002100545724c839060000a313000045000000757073747265616d2f5175616e74756d416c672f507269}
\pessHexLine{6d6974697665732f4d41552f4164646974696f6e2f4852532f43617272792f576f726b4c61796f75742e6c65616ebd58cd6e1b3710beef534cd1432544626cb5490be507700cb70de0383f769a43106fa8dd9144844b6e48cab25af4d4539fa0c75c7a689fa0f7f64df2241d92bbab5d4536e224880f9276391cce7cdffcd1d787c9be2e5746cce60e7a591f463ba39bf07891e321f292c19e9410162d18b468}
\pessHexLine{ce3067c91394c82de6b050391ad82b79364718b11d9022436511b8851c6d66c484a4840247eb5321110eefef1f1c1d1fb0646fe1e6dad87173169c202f92e1f5242974be909824a228b571c0c984c70baedca2d89333f6c88842387186963dd87bcaf6f29c9eb4623f3e3966fbdc98d505fb9e3a21d91177ec7b718ef93391bb79925c1f7e917c09c75872c31d063333afe32b4b563b348a4b986863f492fc58}
\pessHexLine{6a93c3d4e80204c1910be356a017ae5cb82439a19d782eac136a165540a6c90e85ca01e1f3ca864d511cf8449fc5d35e2ebd213084d1cba43e51aed6674e68178393b9b0a49e670ef0f5429c71892af30796daa22545f4056ea9096394b94da6dac052186f0b29d5e124a1683bc10673a233fac2551e96ac965e59e56f748c0e4e9e13a6bb3707647f8986393c1fef7ef7ed70b4736330fa7a341c7d73e30583}
\pessHexLine{230dd679ec84878ca8e052fcec0d5f916a7a27f98a9c668158c50bb40406b679d92491c4b4f2d82d1c9f905d1633bf942467dc88f0e6175467c26855786cc7f0d0f04ce2039da36458946ec5ee7b204b836417edfcd5d33c8483009fa7c2c3a2a7c00df968b8d9401b2628f532e01291886c46e618901f394ee3cb67dabc3af07c402fd238060ab03e8c13a0bfdef714f8bd119cd6ab4472bf0ffffd01f7b496}
\pessHexLine{7d78fbfb6fb04504aec12e898def90925ed0ce4aa3f37dad66a67e61702a21ed13ddea64a9e33bbb2a8a3e2387948dc777361705a4b4a3b5ee25fc5ae5404127d2c1d053fe47cbe0ce16da446756b664fe6bcfcce8dd42818adec39dbbe01d52a4ca671bcff334f3c7ef7660f07f91974302dbb352c3cf0d027197098b725545eeb64c0c54482c0a0e7363f73b7ca48d648798884bb33686ad0c91e191f87145}
\pessHexLine{548fecaa85db4c56346f844294684e19c428221c296b2987acbb47da48a37f863b15aeb5f45621e263b222c16cced50ce17d584b6aaa3ae1114d1934a75d6414a4b43f969be6acb4924a63aba0600a252250e88b5f45a12f2e24e8d77c45e812b9ceb876f1bc94c828f82958fc08b65a7a099c4aed6722a5531876fa1d727aefb22371ea3ecc82fe3abd7a3b15aabb75fa1342be10fa6613ddbf7deb2e98a9ec}
\pessHexLine{af03800c5a50f0c46a29a9137af2c3c46003f98df6d0a342ef39d766e8f46c2649442b0a92758bdc1214690cb1d43a2c370aae2f45d485a81d08e5fb6b2b26825cffe382e680fa518e39e1cb7ea056775c62c6bc1587decb1851febdad90ae8de9af8b66306b00ef197c4d59b86cdf5af9c67e383da5e12b1339b610a06ef3670427a4f8b5c648ffd80ffd26c6332f4b22e2110516a389805efcfb4f156d0d0f}
\pessHexLine{44abd3f49146b0bb4e87f0a43d514f77de62be6ea7f83ad5d32660f17570846abcd1a1a28472b84a63b0cd63e9ad2bd3ed752c07393a67cefd48e3cd7fd7be75bfe898d820f7f6cd5f95e64138e9ed9bbfaf4a55a52b5a6190e76d4bb6f4a3a8a7798c846db1a3a37769040d585751bc0e8e0f0e894bacaae2a12e0dc1efea21da1a87912e4592db3695adb214632f8af99f2421eca1bb05bac019afce344b78}
\pessHexLine{1e74bce840d3213e968e7486ee22c63f8cddbac67f741db8b2017d366a7783b6a267c220cdcd14e7961164f7e92a76de7d2b8573120f542eb8f2ef5bbb693fd1db3030f0f807b47d0a6c8e3a71228d7da9294d7e7c0c4e3c0ca0fb56154b2df3f05fb5e09d9eb68cbb72a4d2d4396f85c93664d24d305e6ceeea3a33e8e49a2f54e4d6e0a201a5a3ec9decd83ed36c54029acd7dd2b4faa9f46915af917473ce}
\pessHexLine{abce4a2d7f667841e11fdbaaa53b553dabc5110c555e6aaaa797b4d0589c3f6b0f8dc1f2a8b27e23415830e8489ba2ba3db66e78eb785bafff4477426dd82bec6444eff182e83e8c17ce8cd3355264142ef1e490bbfee6574569f535e156d8f528d44d91ed3b3154818ee4d5f3bad5e42f75eb133bf5fe2ebdd7e8f1090790d608122b7b18f3dad5bd3dfe6dcc1c3162bb5d35a97a46bdddef8b79ea7fd1aa15}
\pessHexLine{45c9e3dcf97c1e5717d683d26b4d128118bb3d5ed3085b9ed6845db5bb2494aae1e3d2ff87fc0f504b0304140000000800000021006126b58bf3070000c01800003f000000757073747265616d2f5175616e74756d416c672f5072696d6974697665732f4d41552f4164646974696f6e2f4852532f436f6d706c656d656e742e6c65616ebd58cd8edbc811beeb296a9143a444d3f608c10299c504989d8c1363}
\pessHexLine{c76b7b66163160c85c8a6c499d50dddc66539ac962ef798b3d267982dcf3287e927cd54d4a144949de649183c626bbbb7ebeaafaaa9acfce06d7267fb26ab174344c4634793ef99cde96a9bc95712ee82acbc82f16646521ed5aa662702733191732a552a7d2d2551e274b4913f19c3295485d488a0b4a65915835c32ea5c9617dae3249b72faf6fbebebf1183abd22d8d2d2eb6bae841c6abc1d9b3c16065d2}
\pessHexLine{329383815ae5c63a8a61c2db32d6ae5c5d650bf1c6aa95726a2d0bf1eaea1b7195a678325a3c3c7c25eecb99b371c2cf074e5f1bbcd652bb42dce8c4a470e74be5fe103b88fb93b12936e8c261fb3b63078367679f0d7e41b7ca491b67b4c13a251090c91524d0dc58efd81fefee6966ac351bef6c62fdb2c4f907ac6e57fc7155f823999c3b82c5647288d6e917fead8bed42babd8d1efb41b54bd06b2de91d}
\pessHexLine{2d602ee1d54ef64c3952b5614505b786dd0d7b07df4e3e683aa373fc16df8ed9d2ac4c955ef8ed7295bb27af5ad0c312da2b031afe7a2b02b67aeb78c35f5229fe5510f31e2be79f8f298f714438f9783139ffedd964f29ba9f011d6f14a16c81ad90ccd5e342100db8c66f5a58b67489d4286c00ed6b155fecdf752af9535da5b7741af11fa4cbe425033e1dd112fd9acdc4ae7cdfe61c0406aaa028fb80b0e}
\pessHexLine{fc7d2e130ef519bd684336a68d724bd2860ab5d058d06bf6d06842e895ae204631781811844210fc4be5bc2184d38abed730f0ebd8fd40431fde0b5646c3097d203d1aed3fd2c5e580e8e38ffff08f88963f22d648c15fd3f9684cb3275ac66b897d2c52b88d8972b3c1af20fd0599955cc41f7ffc67f0e97a173fd7ccc62aa5887f7955dacd24dca65cc79fd7a543489a1ea16000c30527b4b8930b5500f5c2}
\pessHexLine{3bd27e155c1bb6c0f1e7c5f9b8facf64144cafeb2e247c41809dabb976e1cc03b951309e933964625c54914084c04d3de6fb5aa761653ddb780beb68d893153464f3252fb0541f28b69f0f08337fa1695e6aaf2cc44fd3e5ef483c86635ce210467ec368170c6641c6193455c2b9467d656c8709a5859806ff14a7f01ca5d2e3ca1b6b16365e359d817544df202d63fb74ad6c52c2021497b1c8e315fb25565c}
\pessHexLine{1f140ac4ef463cde96b0f1367e32a513498cb253094c6b7b2f362a75cb9170a6aada80461eac0828f64b8a4695c266e84320f4a89da7484e2b7d4a6aae5b103d15d0e50cb0e1622b9898e200936f1565a83a9c5ec5b4b4c5f55e76457c7887507ff979201a55d6ce505e1ad5154897142a13f537630c1398b3907be7fb4b77d43c8e837515fb4daab87578e7cb3760f2d047e3dc879dc11f926b690365d36609}
\pessHexLine{5e8bf33c5340cf6d54952e8720517a6db292b1fd34645a68f4a243c18d2d286ccd130b13f2d1d5be2e79b93f44da1fdf6efce5b19dbd06ec6377e3c151faccfad8f80689a60602b7c8b0a3e8202d7de59e8066d828fc1aa88379236aa138e4d3e1923eab53a3b3564358a0a523e901e3fb7db9e3c0fbe15854f37f51cef04b925d3a8dbd51a94cd09923f95de46ce9a1088bf4a531508e7711987e3a18e456ad}
\pessHexLine{99c999656a960d016fb0658327c35a8b256a9247ffdaa341df919a1ac0e51867f6a9f858173cfff4c657ab0911ae14f5c5b52f84b55dfa50e03c8a7b317a5f9d196fc19db68d68f11e47e3d1d87adaec50788726e9b222eb16fea221a56a6d7ba1835f0d8fb6668722e389057a873d6dec040ca3ad3d7c36e2137bb0f8f7287cdeef1fe5231a5e2714ba5a6f64fa29ffc61d04926a19925fea14dc873ddeb5e9}
\pessHexLine{363e2d38c77be93da617a5f6b3a5e07d119273ba23e0aa4fbf0bed79191f98ae295c3bea2145699e91b8100f36a7083351de4cc6c363944790b78726dbeda16172426e76c6b44a681516bbe960d1cac4e9ae9f1d89c4bd37fd58a2d50645db56806925ad7ac1bfff55bde32a7ea11e2182470bc178b13d665e67089ebcf31883acd926d3ae979cb031c2281b8589b69e758e195dcba750120691b6b4c4d481f4}
\pessHexLine{e6a838f7975bf019ffa254157f36308bea7d5c40d85bb91eaa3800d9330f0a9eb1a36d110d0f6d09307ef870ba1e6368f7d238c60d631944481a53dfbb563d4e7752b86ee24ef30949353edc34aba68230f86633a5d20fe4cbff7bd0cd2c7cadf0627d02445a7e4a0ef848f86b77637aef24c57e42dcf1f6de8c68664313d2eaf05da52744a38df30ebd30d2040ac51ee5ca94598c6fa798b429a61cc424399c}
\pessHexLine{66136bdcab8d6ddd93786ab42ab0dc2142c2f529537fdd6fc93d170a9053bdafddfb87ddcb09de36afe91d82f26dbed6ccfc1681cf173630cc89eb447be6dad2e1b08769f70d694e89da5f33789ef606022ea5b9ece686f12c686ecdaa79670b17b5797d313d8867900b7fca66870f46cf4d5272efbd9385292de6f51baf7d28beabee56876f6ddbb1bc3efb864b2e6809627bc320bc7fd706b6d7b4a3e95734}
\pessHexLine{547368f59f9404675b263de8958aa69a9f66e265658be3abc939c90cf9f97c74a01355568e9b97c9c8db1bd0637ec0e81f5ebd2a33a7500489724fd37a960958bfeb1de9a80a6d7d07edbfa2ef461a3a01c87f0b097cb7f30c62664f51827a2d98ce8eeafa9fa00f9c7b6000ea2039ae211c87ef1b0c377fe300d94f7f4649dbb90af4acea5a42c5bb58e9224c89e047bee9f77ee53c3c4c7971a0b0005897c3}
\pessHexLine{4ed404e8052c79895cf8f8b7bfd77c7fe0489c95b02df531f9bdccdd3274063f059f8fbc90d6a781e14ff948d2d55ef3da517b7f461da71dac2ab853ae6c5ac4a6b54bb923322ad1540e4ee84814a953ffe7e837e2ff00504b0304140000000800000021003f084293f8080000b122000051000000757073747265616d2f5175616e74756d416c672f5072696d6974697665732f4d41552f4164646974696f6e}
\pessHexLine{2f4852532f436f6e74726f6c6c65642f426f72726f776564496e6372656d656e742e6c65616ecd59db6edcc619bee753fc45806059afe868d1a48d5a0790152115aa58b6a5a01786b01992b3bb539333c470286973b82ddadbbe407ad7f6097adf47d193f4ffe740724fdad5ca0dea0b433b33fff9f471e6f94174a2aab916d399814116c3e893d167f0a6c9f939675502c7450176b306cd6bae6f789e446f79}
\pessHexLine{c159cd736864ce351c572c9b7118259f4021322e6b0eac869cd79916299e12120cee4f44c1e1fcece4f4d5e569121d3766a6747dd4ca822bcecae8e07914952a6f0a1e45a2ac9436c05085370d93a6298f8b69f25a8b521871c3ebe4ebe36f92e33cc75f4a26bf7f7b99bc545aab5b9e9fc94cf3924bb3078f2f8536f313258d5645143d3ff845f411e03a646ea9b00679f6702bcc0c98c415c3b544297348bd}
\pessHexLine{0e70ab741e455768b9617aca5109992feed6c0d1733063371cbe95df422a4c3d84090ab147d23928c983e008771338bde17a0e536638889a24b3cc34ac8093571757a0345ca909d20b0c5c5f61bfeaa5d711699c63346e85463eb216392a395318b89a95f8e7adf2fa91ca1877a3f03f10064459f25ca0f4629e9069daaa2115f03ba31911bdc7f35351a33b2c316e65982cf240c8aa315069558a9a47efd0a3}
\pessHexLine{879f0da16215d789e1774787bff9f5c1e1e79f0e47879f1f8c46bfba4e9ceb5e2a45e4680c065292cbd5c46693e60d65e0d5d51f40a14f26e83228d85ca110720c4af2e91a793f00699bc019667223df4b754b51c3b0a3f36e58d178430c18cdd1be9c52d872c94586bfadb528346b748d79633322d5229f72944ac6664c66bca85137669618f3bb0aeb4218f219e5b7441fd75833bc9f92cb7988c79424ab1b}
\pessHexLine{c3520c55cd33da8aa21ba6855df99ecb1ba195b4897804179aa1a7bf56392f125e56669e9c5152a2058611e58f51a42a2ee114b9e63c7f89d9f4156a7e59f18cd2fc00ce31e9743fe328739044531c430635b5905308f9c3ef30d2b4108e5142258046e67cd26373e1b6039381447d5f3113c380411acae3a8a71a0c30b009a7dfc45ec67104f86f3063299e63894ddcfbbffe1d52fb674c3b6671c77175db9e}
\pessHexLine{38a523e9fa23b8738ec6c0608d7f9c3621cd4e7b5ac1d10be45da0f633b4e905cc747d75abcef9584dc6c65b8b35da19490690aaa88b27b43583a498119a7b47910724b1ec288398701c255d2e528c7351ff4961275a439af79a1ac6c30782ecab178db39263b746cdeda2b7cebc1fd7eda51b689c061b36c9961e4f63deff71f1c418cb190ba0b38cc5493d2fcb47d15829dbc93a192e24d6d3c9a1258c77a3}
\pessHexLine{4cfb94a3c7d2860c49cd8e245658a0f23247b12b666c25b64d62571605256be88246d912f76323d4ad1d28141edb3f69bc312af4c8b2b85507340dac3cdbb7d6547898bc9452bdfa3e828de5d42b6eb8fff3dfacc97b5420d2fd00c95df0c38b2f2c2380774946dd7ce7e4f689eaa977cf2e4f67437ded94b1826bd5e8ac1dfdb37a41b5d01a76d6ce71fbc0aa7ba65d69ec6bf756e225913dafc4de67c123eb}
\pessHexLine{5b25fa6ef334d9d85f6d2138c044800a47b9cbf3000d6a5b21a130a80cf06f37812d92e37738ee8d3b162944c102d72d8ba1037eb63a38214c86326c8f75906ad210bd074eb92d97829725a3ae7db2b666c68898aafe60b49aee563ebe5dd4c691d06e70fe5b8fc56acaac237b8e04b93adb50bdd29a1883e3f7c207574cdc423222b3a55330b15abbf5c3613810030221eee97154a573e491e10743ddf5191b}
\pessHexLine{f55ed502aa6bd7b6154f36631241d7a0a7cfc71f7b82844e7b6dbc967ec44f0af1b09e716be88aa9ed3afad88add206b8da89e80e430ee04b72cbb7dbfa49d9f9cef6c92ddfff44f8bc5872153ef7ffa57f0853d1b12f877bffdc2aff43474309eb68283b7569a67be37a809c4bb031bfa673f82f644371dbdcd4747ffe55ac8e3ebec9190e77f057bf6853e4f803f4f83404f85417b42a1a7c0a1c7fa2bfd59}
\pessHexLine{0722e531964ffc188ab6ea4cbcd03b7c6bdca1c10fb6ccdb78b9fbdba638e8355cd6ef7f31ada42b1db1df3877edc3c08cabe2d00f6fe19dfd7dbddaff7f0e7d1e3117165458afc1ffd18c604be3c1ada66b868685515d2345f8e42fcfe86283c91ae1125dca747751e1a3a2c0247ce053c1e5e822e2a9b77f86f7814fc0347b7fb93ba149c9aacdd512c7182f660c46dcba822e82029e2413b1681c92e477e8}
\pessHexLine{803e86248778efd07e0b215bc73c000ac9a42550e860de5e6efa10e0d0ae3b70586f45872d23a7ee4e1051c8bc710e7344532e31910af11d99d165bb453152141d54796241b4d053498f5009b98398ada0cece3ddbc0f3b367b0d183c4bd75208c7b9d2ef01fb3aae2321f6ef95eb87ebafddea1f4ef0798300a0a827197c9e88081e76277e2f6a0d1cdd2b9ee6bc053d0117f17f1da7f6fd92258b8000f1f5d}
\pessHexLine{a4cad0fee8aed62def82aec069e491407ff08196d2defb5fd8e10cdffbd2f971e702d8b0edbac54a96a71be43e94ee5d13e95ddd3f0f1fb3b6a14c94b6bedaf4ecc0f52e3ef0b77bdd5dccd35ae5c6745ef582932ce3303aca8a9e7e309021a6f4c0d05e19b70f0d742fd55edbb7196a9f3db65bfb5aaba966e58abddf488143777e2274d620f63e2ea6d886cdac241d93926ecbc15d97fbe41ebc6950e2b97d}
\pessHexLine{494832269514190669937310dce76616239ef277f9ce5995d3c6397b3dc771ec05afebb51b5c796aeb8d15c58115bb3639fcdd04d328d4de4bb415d72b36f732516f1b42ad1a2bd7131f609eacd8b83453b697f7e2f8a006ba4dca70cbb0b5fbebada766dbc2211f88b22a8469724e8fa38609090ea2678ade9a64d65da9b2f6b1497c675f63c24bd8ee11d09c88d754f46286276fdb731b52f6c158843292a1}
\pessHexLine{d9f71e99768e8b2d81a0aff52dd24cf5a5cda12dd5e040ce2e15e1de7476485b34b96f45db7ff1075dd6ad4ea4feb5604ab7009aef7c99d70f987f377d7cd90cf6a89b183fb40f114ff8d9837fdfffe51fa1a9edc56fd4721b2d14d90e3ea76269244eb47c7bbab4978333744c9047b8ac166585d286b061cc5e77a1c49385dd71c5d5103bfba21e62eb9ed669c97fedba050b394c0787942ce6bb47d8befa4f}
\pessHexLine{e82177b9261f1e17e8d711fc1247e7335888d27ea3a79ea3c7cbb3fcaef7a94ab14eb4fb526e45c5dd652c225d845419e627fefacfbf3d90f3570f174bb2c64e69e98e52063c78d0a152c771ad45e34ee39e72518488d7fef7e0b3f87f01504b030414000000080000002100f6bf0f3b89060000801b00005b000000757073747265616d2f5175616e74756d416c672f5072696d6974697665732f4d41552f41}
\pessHexLine{64646974696f6e2f4852532f436f6e74726f6c6c65642f426f72726f776564496e6372656d656e742f5265736f75726365732e6c65616eed595b6fdb36147ed7af38c35eec455612232bb0001990a64137ac4d6f2e50a0300c5aa26c6212a992546c037beef3b09fd85fb2435277cb89e3257d9a8104162f87e77ce7e3c743f978e45d896c23d962a961100e617c327e06eff288bea2240be03249c0762a9054}
\pessHexLine{51794ba3c07b4f134a148d20e711957099917049611c9c40c242ca1505a220a22a946c8ea318078dfd314b28bcfafdeafae6c375e05de67a29a43aafd6820925a9373af6bc544479423d8fa599901a08baf02e275ce7e965b208de4a9632cd6ea90a5e5f7e0c2ea3089f040f7e7bff21b8125c4b9124e8e47321a558d1e8771e4a9a52ae3def78f483f723dc1033d944237219520522b6eee17c08abf9302fe6}
\pessHexLine{a3f785012a3d6f820349a873924082bd92f105a42453f009b400c1295cddbc99f8f67fd93211712c12e603e151f9e0615f8ceb97cf0a564c2f71042e870b718c7953bbb062920660d68e854cf304d19d535cdf0b45ce357a4f34d0350d738d834bbfec840d4402b8401015264fdb402316c75462408d703d12994c8642a125a5594a342df3e67082cf08d0e9331f3292511968ba3e1f9ffe321a8fcffcf1d9cf}
\pessHexLine{d3c0668e93942a64036d26ac9b251c267828d22cd7648e945034345d9e2732cae11abb221a3d673a78894e7cc868e8799964b7c6a384a62981057e9dada8a32c877393d2210c4c333ef41880c164f247404d8749181f0e3dc0cfa0b0710eef0b3204d7b7069741f0c5b98ff45f088999498da90089491308689ae9cd10be7dfdc7ad7ceeac0d6a384bf29959c0adc3c300790271ce81227d4da22e7e8532086a}
\pessHexLine{977586cbfee13050e8c185350ed646b07e9d279a65b8cb180efca99a1fd8d88310333d84a3624631c734de3d4d3b0e6ecd2cda3b930767bb2d20161730dfa09910f541593396d9d8f217ac4113b9a01a232f1652b8c5e1733f6e3eb4a2f5a11b885f79dbe3a8dfc783c0e25ccfeb1b9295f2e22387e74c5772534ceeb6722b2713f127e5b5e11edaf89dc65008896cc4af530b8e89aedc6a054c4bf53f547d50}
\pessHexLine{15310081790515998351c1e5bc01596431131ca574277075fb1b943554e84290a7850db982cf4ba95e30a937f5e9520c2a4468da4ad17da9e84bc1b42b717822e81d12a7f0e91576c3602fa5fb5e52675d7252a76aadb302b04be8ac2cb655ce4568a7b77074a3ee15bcc6f42eee3b2cf4685fc3484faa4a3bfbc920e3516e4f37074cad859c2506975dbbdaa059e882e0858e62c5a2812d6b7e874bc21714b3}
\pessHexLine{71cfc9034747b03361c6aacd5715ff016714cc1adbc51836066724c3033df22d5bcdb8aaa17180fb18516bffb8ed5ad930e1372c98c76a6b22c3bbfba62ad6b636cf77da0655b9f9d2e69bff87ad304682f1e11ea4b703e1084b77c34b0e2338c57e382b9fc6c3e11dc42fa9ba2458152fcd63537c380ce6bb422b4c7a2eeddfbefe0d99140b495293aed97a66abd319fd32c3b07ce8f69b30da436c44dd6185}
\pessHexLine{9fad91533052ef3576c09e89f06a863f341d2561de0a9104aeee1e387620627bb1a7445e216f136acfc6619544e8c1f9ad83c1f86ebdbb32d5f9bd74783c47ade547f0b047631fcfc9d2f8217edeade105c78a0a608b5725c17de8edade9ed78dd3ba845ee696b45a3724ee18e47234095921b70051438aad655117ec56b17c452a4f6c2565c501b9759bace0857e6fe05784d7352890e5dedde3533b7d6acc8}
\pessHexLine{4d5b456311e6ea40112dc5b38701ceec5d7bb9378f5b82592b238b5b643ed8e50be75b836388338753a089a27052337b3f2dee75b0ac6a9fccc752e80dbdeec7d86fa9b045bba5c1aea95dc402120dc9b77d0ae329d2a92a30f0eaa9487cdb5dc7fb1b01396f10f9139ef324c6a225250ceba2e20d456340e1f4fe3c5f7729be9b9f8fa7f70773fca4caa2299608e4c6f883b632eff7cba90c0997d55ba7d10a}
\pessHexLine{f5c5484b9658330e6536cfcd715abee902bc34011ad81fef5a179f10f2f6c9f570b4c16de3c7c3da39d490720c6181e29d3814bbd04eca1b2e8f8cda37c7975de6ede1fea8b70e9a27047eeb343e98e9f70be923a6a772db65c88a184992d18a457a096eb488eb77acd59b0f7716abfd13d110d2ad343c14ab2024b8434bc0cef607ece013c0ac3a33ab4e5b17865d7a3f334a7f3aacc61a6a9f3ff0da646d0c}
\pessHexLine{4e0ba43a57a47d0c25942ff4d2c56ea9525658e84d55726101b5202efb1f39d3a32897c45edb15950c775d4433b451fc52d0fc01c0bc703797d3bd09e00cce9cc1831940921ce38b6c81f0c2996a007e08274292844fe2c3a1bc2e1d2b3f879176cbc9598ef9f51b76e11e9a838908ffd09f07ec6dee799447f6df9dbf85fc0b504b030414000000080000002100b71b3fd199070000941b00004a0000007570}
\pessHexLine{73747265616d2f5175616e74756d416c672f5072696d6974697665732f4d41552f4164646974696f6e2f4852532f436f6e74726f6c6c65642f436f6d706c656d656e742e6c65616ee559dd8edb3616bed7539cc502855d68388951e462162e309926db0093bfc9142d104c048e44dbdc4aa44251f6b845effb16bdecee13f4be8f9227e93924254bb6ec384d0a14d8026d62eafcf13be77c3c644f4fa20b5dae}
\pessHexLine{8d9c2f2c8cd2314cee4d1ec0cb3a139782970ccef31cdcc70a8ca884598a8c45572217bc1219d42a1306ce4b9e2e044cd83dc8652a5425805790892a35f216a5a4028bdf67321770f9e4e2d1b3578f58745edb8536d559eb0bae052fa293d3282a7456e7228a64516a638163082f6bae6c5d9ce773f6c2c8425ab914157b7afe0d3bcf32fca515fbfaea157b68643617ec92af756da3e8f4e41fd13fe13cb535}
\pessHexLine{cf21d5ca1a9de718d0023774b2d226c3c5a2cc4521946da2443370ebcc44d17325e0e2d9f36b287197a404b7d2d28f993645e5c4d1aaf78f1ea45a0a53e1dfa12670ac8694ab54e42418d5ea7ba5570a85501c853369ecba090a5ea3dbfb0f6228395a6756dc9d4d265f9c4c260f6e185ca31b0c501a01b95e01c51d719539f7de0a45c5f173d9a6c82955bc40155961c846235ec0538a14481925756d5204d1}
\pessHexLine{41ae50b4c2348a2ed2dbf0a2985684586df92de6b212ce5e142db9916ee547a196d268e5003d83e786a7b978aa339133519476cd9e282b0c86693969fe1445ba140a1ea1d54c640fa565ffe656bc2a451a45a5914bfc81753473d87f4bf91a11022e1367f08cdb31fed151f6223e7b6e59aa39341ae3a0378d00defdf25f2ff5352ea1662bf4ee97ffed7ac632a860d4f7fa18cb65348137c17463b5598113b8}
\pessHexLine{1fc3ed1a167c29f02ba931bbd249a957f86fe584fe05ba1073def389c558f0d66b62456529be9ef711e5db8710bca373f0322e56b7ca963c678d3e6ad06f988235b50be8768d4a15b618bc6ef4622726ab4b7b43bd73029712b3d5d4ea49a7815c535065c558cf695e3ba0a91e5d963d0254a70cb0b808c68dee45db7194ea6a20a36e339754b6a381c2d89fdf9005d2647af658c1ac56d0870aa65f3aeb2c55}
\pessHexLine{da3696bea2dd758b60dc7cd9ae0eb236760610ed678255eba240d84df5b01577c6924c56ffd1526d698e3daa84005121e1c53d37b57882f62c542db09f33523f25f5d3c016dc1889fc7008d51746cf0d2ff6e1fa0dd20f37eb0b69d21a77866dae8db48b82e06505752af8566db6f9b2c6d03da132a433ad648a01ef4d025bc9cce21f560722f149297d543eabc3269371f08cc7d0de6a69fd6c77cc9c3e27e2}
\pessHexLine{6d82ba9545cfdf69b30f83f79b8769d8fe16b9b08d2adabf08ae4221efaba6602a34a8e3a84ea5f59b7623db14eff44bf81395d676b8e39f05ae5588c168b0238e218e718b08994848ab47246e5ddc3979f753dc6169eff2581361c33d5ae56b787d3cca71b4272b4e045d3dc1e338252a737bbe69396e6fcee3f67089e171addc89c6e8904bb0c3020f3ec2737d0d1e67a9f0f8ebd21ec703d5a033836dd53f}
\pessHexLine{d5d134f75382116f6b490ded4f60d7c081e94d7531105a525951eed4afa779dc2a96fd19f852b812736c2a9c3b60d49e49a8361ef7ce0632e79bef88de02ef611ae6a08ddc2b0a2ab80f89372b783dd47b847cbae06a2e8eeb2167fa700b1dd13e58994dec09eadcae9314e754fce8f372e6bfb249380751e4f7dfba8538b4e1386863cead4848edc685c3cb1255906e338685ef96d0d8c06a679da680c7f24e}
\pessHexLine{64df124b323a2209373d6b1a047fb5142009a6b6a1e81fdfcc84fdd198267361137debc742e7881b5a52a2b50a870ec20fa0ac8f26addd882ef56adff9dbfad3d86066d823aa93d3617f5e711caabdb54ad5c04339740d517210b81b9ceda9eb177f93d4fa74fefd72d9db5c2f530bbc54a1cd9ea93d59f20a14042a6d272ab0cba1518d21347458750379afbc2790376f3a4a1bb55d583b3a9f7d76d4513a06}
\pessHexLine{6edbfad95370213c4a71bc81aaf11e963d2d75e2dc3e6e6378a83506809c95e0a52ffcbcd3c6d158ec0f9f86eba8321ac57e95638dff35ccf3696af553b1cea1688eb0d6afcfc1ac0ee5af0b750bf48ce795e81d576165ea5388c4e21612399bb1a234c156d4783e7c9c39d5500cde0cdaf31541479c5bbae94c71c7a71ced54229f51b68390b7167dba7c7f2c2ff956f518f8e9eeda0d68cd2d2cdc54dc8afc}
\pessHexLine{41f8f9cde3d07debe93c1cadf0fe8457192871da13478c76ade5a3ae68ecaa15df77e76a9039741ddcc0da7da2191cf0dc85ad09928646cae5dcf809ed3d77b7686f20dbf7373fd11d9a7e0743f62943b4e4921edfb062a47296f5ac7ba1debcf0b557eb2332a39c59dc6e8dd80c0fdf339dd67495ba0aef670cef0624ccde86ebeefe1bf5b84970a3fb821ad03bf3668fcb2013e4f242e334df9c6c2ecccf61}
\pessHexLine{246718098de3e185e3ac25b73f17ef340486c82ab80f8238e8deb837fc1f0839ee5efb1317b5c7d6f1445df8a5a7756e6599cb542219f68676bab10eede6a3f6d299f90f5d0a77428b875e297d2ae2ddc78256a06c5eab6370add3be5e07d5ed555f82d7fa7ba11ab303bb8ab716378d10fbf72f4297dec090ed6ffe0f77ec48e2bc7945eb3fb5cb0ae95ca4b5c52f389c489ee7b855ad52d17be63fe68eeeb4}
\pessHexLine{93f6297d1fa17f685b23b122714dbda5773ffffa41fc8e66785e232e99eb8eaf446917fed074af36f7c78de1a6899b39fa439ee80e45b445f4efdbd75fe9f72820028fed5015459c50c4db34b66335a9f1c43ee2a909eb52a8ccfde7e0ff66f903504b03041400000008000000210088444419e40700005619000041000000757073747265616d2f5175616e74756d416c672f5072696d6974697665732f4d41}
\pessHexLine{552f4164646974696f6e2f4852532f4469727479436f6e74726f6c2e6c65616ee5585f6f23b7117fdf4f31458144baacf64e469a364a1cc0e773daa26e9a9cdd27c311b8bb94c4de2eb947722d0b41803c05e95bd12f903e1468fb09fade8fe24fd219924bade495e3eb05e843ee00dd7167389c3fbf19cef0e9243955cd468be5cac2a818c3d1b3a30fe08bb6e4e79c35199c541538a201cd0dd737bccc9297}
\pessHexLine{bce2ccf0125a59720d270d2b561c8eb2675089824bc3811928b929b4c8914b48b0485f888ac3f96f4fcf3ebb38cb9293d6ae9436b378165c72562793a74952abb2ad789288ba51da024315be6899b46d7d522db3cfb5a8851537dc64bf3ff963765296b85232fbcdcb8bec9469bdc92e2c6fde70f3e5e5efb273b651ad4d92a7939f253f871742dbcd2417162ab5e65ac8252c940606859256abaa42c370175c}
\pessHexLine{aac5425522492ed144d401340ae1d0708d07993e370b87197208d1842c34afb9b45c2757b875fa410a0dc39d99e5b7b3a3e98793a3a3f7af3106b8118f8f478355c024f05b612c11820a200c595d799125acb8e6906f50ed16f52e6ccbaa8ed56440ea365aa905c6b535dcb810a11249e90cb76ab9c47089126509bb81fbfa4d7ff5cbc9f4c35f907e1281d0121e1412992c612d344f1c5a0c41c1720a06d31b}
\pessHexLine{3016ff5d223e90493848e107dc48aee5371c39846c5a0b37ac6a79e69d6a106d0519445221e795924b433e208da313ec5a6d8f57ba341fa18fe90ca96c82deeabc8f4e60b21055c580c2890463da1aa51788690918f0cc8150b29a1b0436efc3671f70c8a664a16a5499e515a95a10294950130967482a79f91c45fe9a597ed1f022496e98168ef7ab17cc3298c1e5a6e15fc3579c98c990193c17127d75ced0}
\pessHexLine{d4b3ee2b317f4dd89cc0a703f14cd139768510c995d68857e78357de63d1c9a2463b056a526d32401b4bbe0017edd308d2208fd435580e02de502c58a697dc7ab1b39e69d0293e4e00ff8c5605191576664e81bb3fff0d98fbef98e8eb213ac9f52c410c233636c480c49c88f903bb73bbcbe0b58ffbd7448e9bee73cc9c987384168c06a2b8b51966c7c85aa16342c2cc8e87c29ed990a25b8f3a4792b3c821}
\pessHexLine{686d10536031fe2121b9df1c2242ce207bd12894714502d2a04d0afdd5b5870fa55425b0e6207c62695b6196f25b0415582db0844ca2a20ed02e5f038e5ca548b6384387a554caaad601d5173daa3d1273c7a1d227b6c26ddaa7b7431fd6a91aadd7e6c52004e706abf84f17829d25f990a6f9d6123b441f10c4f25d5bb62298dda5ecea692ca20f19a8fe74794191f1b9f150f53814b91ee6fbd8f58a7af174}
\pessHexLine{e471588b45044146323cf59d7750e5b81cd33adfaea328849cec0c5a54a209bb79852d4ab0ec18afc81f2f8557ec86c3cadf6133b8fbee1b58e2fed4fde2f23bb80ab90877dffe952e9b17c2fc490969d149cbbe3e68381de33fae969d515e3e7f8dc21de5b8a7348524ab793d37980a680f5e5175d3db6bda1c6316973eddefbeff27822c45c1f493af33b3a9ebbbefff156dc16ee6cd8d09f1feff5964c922}
\pessHexLine{fa59dbbe316685ed0b9ef43fe03662ea007e2360b1a96a18e9e49a512ff360c58605232c4647bef75efc7fa6a96e1ae708bda850ba5ec39537218d3938670db61a654a85f4f39d937d019deffd0dd80c614d7d08b4f13bdad0cbf0b9bb18fc06cf791d7d18caaf2b5d64cd289683684548cace23a3c8eb73eecb2f1f91d2e16a857e2e8614a4fe7e8e9cf3e0cfbd8cec4a8073177d49119f7f81e70a8fbb557a}
\pessHexLine{8e0d9f2ad2ed1afbcb4558ba68ccf123995b30b385434fd18f3ffa24d0d8e0d77cef2b05cfddbc27febea55eb33743f4ca0a13325cc35568db25a3612532618b4aa3cb63aecf350f23dd4ffa020d5e98c14b6ed09f05cfce6e70a28151f6da77f538e02e95c62ea5a64ccd70f4e4156438afd8cdd895b5cf98edeebdd18f7adf65356b42822c5a198adf27d0c58d3b3dbd268e381e6738a8607d7c1f9e44aecc}
\pessHexLine{6deb12631c8badc14110ae1e50371dbce3dca1e97eda4572d34dcf290e4558efe3341d36ee7ff5e8bd54afb8f442079c9dee7d2c140e6f3800594e39a86abe645ddfaa39c7ca4de31e96f9fea84983e4eb965080cd0c3d4d58370ee67ec806ce0a6c4231e0d5642d4a6c48693edc4da2cbb53ae773b59877b7fc4822685cec47bd80ee24cd881e0de2d826c76fd76a3d06f43338c28f7f0719e3ec4b32a3b597}
\pessHexLine{9b09736e2321778c03044b849eec5d2a7b37ea99e1240e1fe3b94fba531db670789658a3aec805d6beeac6d4b9f3ef35b4c60f155b45de8d66bd95c47c6b0149ec5bf036627ba6e77bb66f23e8962899b2951a164c568af5e85321337e6be9db782bc70ec8d957775f983d202cb77bee7b84b0fcbeb05e329dae94a2673a09a2acb87f2758685587873addcf20b5805cd118d73db5ec3cb3c49704d330cdffe0}
\pessHexLine{492e3db619b4925be8be494285bafb00cb76feaef8c23e232710072d885d5237f82c253038e37d2fd8b14f07d9a743ecee09348a77ab87e53b96e9f0867b27e08ce3d4dfbf6ab1c9fec73e253f48e901c20f3e8e8ee2ddb813ce981e3c637af08ce90f9c31ed9de11d3578c83e293f4cba778c67e8cef1ceedbd86c55b2162b440148a922e477f41e05a2aff1c9c735045d13602bb2f8c8375f7ca32b2ee5e0c}
\pessHexLine{17bba89e97dd887308debe8ebf29c447fbd983892c7badc478c8a35d7bfdf8bdf95becedc7a4bb7e5a899765b99ffa48285d0342a5979a91a6721ffff36fffd8dab83752b7ee48f7897be42106cfd21d045792cff9eb1442d59b8bc5228d531b40b801ce7daecfc98e39d6cdb423bc0c391a29d7d44d3c891242f5c461cbfd3cf82cfc5f504b030414000000080000002100afd792043c1000008b5900004700}
\pessHexLine{0000757073747265616d2f5175616e74756d416c672f5072696d6974697665732f4d41552f4164646974696f6e2f4852532f496e6372656d656e74506c6163656d656e742e6c65616edd5c4b8fdcb61dbfeb53b0e82133b556ebdd0206eac469bd8e931a751267ed3407633bd68c38b36a34d2448f5d6f829c0a14edb53df498631fe8bdf7f49bf893f44ffe498a9448891a8f8d2679d8bb33e4fffdf891a278}
\pessHexLine{7c143c28763765bab9acc96c3527a7b74fef90cf9a843ea6f12e22f7b38cf02f2b52d28a9657348982739ad1b8a20969f28496e4fe2e5e5d52721add2659baa27945495c918456ab325dc2a83427357cbf4e334a1e3f7af0f093a70fa3e07e535f16657557f122cf68bc0d8e8e83605b244d468320ddee8ab2263188f05913e775b3bd9f6da22765ba4debf48a56d1c7f73f8fee2709fc56e4d1afcf9f466765}
\pessHexLine{9a6c68f438be299a7a8ff90f8abc2e8b2c0325cf8ab22cae69f2285f95744bf33a3aa755d1942b5a39083f28e0e31c4656d1c37c55248c485a7f14d7c0e99cc659fa75cc18ed31fbb36699d64aee3d087c9196f44916afb8227bccffb0c932353fe29f39a994343a83e0883ecfd33a2e6f1ea4e5aa49eba89dfe106c9c0281e0f8e827c14f09ff8207087880ac9407206c84e5e1a72a4d700c7d9956759a6f48}
\pessHexLine{565c93eba24c82e0197c2c7fe3f363184f5ed0977519935be412a2f70501035611790461cc42b73eaad24d9eaed315084e5ef021011b42aa66b7cb6e382bc59f96ef546429e281b37997b0b1c8e205a39830913881b8a44193d7450329914484090766d850d0a2e26419339435ce139118799c916bf0911c93a4657d13085b90e76098933b21d9c53b5a46357d79f7f4e41747a7a777c2d39f9f1e9ddeb97d81}
\pessHexLine{7cb21444054a79ccc2047ead6ab2065b16d75500542b66bd785593dde54d059a67244e1248ea8a565c9492a2e598166b70382920f1b968f48a7901745dd18867681e6f69b5637ed35cdfcd26185640206d774d1d2f21f52bbae2f11f5cc565ca3ff986e6576959e4dcc977c9a7c020a31f43e86511ddeeea9be81133fe8e09c6667e1b04bb32bd82e883e2b26efdf394a725263d99a1dfb995ef924fe27a4eee}
\pessHexLine{0604fe11929ac36e91d9b367bf898a2b5aaec14e3cf0992bd9f479749d26f525ccbf0704663c097176046153e4dc8413e8cca3ba1042381479c60365a2224b5ef314c7991ef7735d80613dbcc9186a1c1f1d69098cf511e2867585174dde408f389689738c6970cc63fb0529b029205b9c12bc1043ba33714a4420ca2141569771be81982d7248d47e2cb3dc843c82e083e244bea66571b42a2013b262c3072e}
\pessHexLine{e30a8840266d1b0cab8840485bfda16ad693a2e261fddb386ba8e199143ae04be51ff6179a395d8bafde23ba2599ce39fe740b07c0589a416aba26e8f370c051c739928218ae7f1778eae50eb60fd37c52aebcfae3bff83c31d33f38af2f29544e42eae2c3466aca2d49c8abeffe31e692ae47a2ab380bc9f246c85241b3c278793e42e942ced841355da4eb8abcf7eefba4bc26cf2fcbeaccd066c105bfe003}
\pessHexLine{8a2dddc4afbefb27f37cfefb774072c93c65351c5ac4ba461c452aa89dfc9b98771a305304d2f34f2e6356b661e85901c80a1cc17e66aa6841313b253f93ae3e996b8c50cb58a8c93c55d75f7eda719694b9a9780f65e4d3eab1c69dcb28d9f35fde207fa46f0ac0cc833e05d2d00137e5fd72c3adc4e450c6c3224026c485b2e53d21ee84b9ad21e2ba953098185a96c92acaf4afda880a825f3d670c2e88cc}
\pessHexLine{e38c6eb7f180e88babb62969d9ccb9cd64b19a98d4b216cc060a483701e7a6a9d76d5a8e56443648cc332aa36d72af3af241960aa9a859aaa40a6230415b31472d5d35e5ef19a4b9a203e5b3c939e8899e6a83bdccd8a61656106c8df0ebf266b18a19664b73c40bc011bf1406e2859f90efff03880ea02565f513feebd8ad9d12925f2ea07489bfb8d86ceef558120bab62a08a59fd9a26d21abaf1195dc3e2}
\pessHexLine{00a4fdfedfc4294cd7c1dc081a0f41ee3aad2f2188effa1372d2638a0ee7d345bf8b287542214a089defaf254d9a157d54d3ae6dc032ca6d1ccc983ebb67edddd211034e647f59dc37cd81c43087c3895e6ee47f8d3ab025a5e2d78fd400457f27badca8c4313d19a2bf2eacded05c7874285f70db2061d9868da0ee4028659a13a31577dbb113bc6023161c54279e1614ff0fd272419632347b8ef189ca3d63}
\pessHexLine{682902c896ffd28aa34de58314feac804df5c69af7ccbe5ed63a4e845b10d8be1329916ae21a0563a1daa5a0749f8417748ee01da315c7cb6549afba0bfeeeaaa2df7dcfd23c2e6f1ec74b9ab583b9fd4ec9ef508439f9efdf0833a2cccb73ba49ab9a9695eac2819550b42b8b84cc6cdf40857894809829d47964821e70fbaa1b204b4ef58cad54178ccf82af1fbe617f7ec1574b1c90e28f5ce36f91031f26}
\pessHexLine{4284a9a8264018cc70f9a17ddb12995b62ac9d2b23e8ac952a5aa69b877992c6f9c3af9af40a39a33cb70cba5175b3ddb611c194d1668438763e5723f85a4f5bc0a995551b860362b43273beb8ec926b49ac3758c7c045cfae0b3e2982051b22b3006b809bfe82116585a0a1a1166023435931d0ea0532e562e020fe231b84352c6d93e4ae54d96d15e14ea7f9216f0c244ef4d091805b0e6a6bb2262f2bf930}
\pessHexLine{004b9aac98cc4e9aa4ec4bb1b7281dbca869559fc1ea86fb405bff2a96a3418fe3df6ed46bdfbee5b0d749bd460a6852600e6856ffc12781878da627c45bc801f4814f12f45be6a2a219b8863d89da59b785314a71cf540f746c3d9002ead1452df1b61ac3bb0f0c918b92b3a2c864e0771ee074c41845131618e0820dbe4be22164a12128eb8c03ec7bf39d638c5c23bd19751f32943f56d3a6b1895a694017}
\pessHexLine{86ea51d33c141e9b8b55c81c5ca56a80559f56df29cf25861473812e1df5d91493cacc54f8d9b491d9b66e7220a876c471776fbcfc4e709e5990f7f3d7546fed8784bdcafc24ff7674dfcba59e0e951ecca0cef00f3934d64b0e6e1adb70f3128a8f602c9e80221d50ac47c574182739e41b4109e57d12a7a5414b2c4a3b34bb446bb13d20c59144f1a9978ba855be9e050529e9c7beba0639bef5dea5d98a11}
\pessHexLine{6a963785749bd1c6602e1fc0582c6b486a9ad72d7cd769528d2e93d64d5d55b4fd063ca4007ca6e7f2c43c26f74ccd70752a9f57b439c485999c5c5e890522181e9422300ca29b2334e4b950a574b8960cfa47af1eba19f6a9697e15cd168aba14ba2564bdd176c53f9748a8f7d400776259a4ae539a019269713f3207bb9a4b2d494deee6692eef015484a82d6527361dceb97b1dac6e7f54484400089176cc}
\pessHexLine{05a8b3b7533408cc0417b278c83f96ce23727b6fb3997b7ace6740fdbdbc91ddb9505312793199d084f83b20a995a0b500870c86ada379749194d67a3c8dddbac7be1da451d43aad17715fdd4c9dc49e8a28fa9a6e63613fa0092e87c4c24475be61829ed2e3fa078516ab233dedc7cc2ba6a8c5533b57e3bfe8ec636b8133c9c0a3354f6d3c6bb56fd4ece60ebbb9c7ae1112fbea1d4eb341b39848a515a327}
\pessHexLine{b4b2927c966f2e1300f8939dac50f7de1fb25657be71db19d6925ce641df9eb2fa741ed5a5b93c053a507fe493216b5b91054aef2ae408e7db629a973c3e529c81d0d8de536c4daf771c9d68d5af5be7bacf7586db19f6053bd34ea81936ddb3c911c73326dc54698da247d8219a9fd1fef6d4d6bf25bab4dcf3e9531ba2c34fa05a267a9feb14ac43f53a47b7f3b2adee97097dcfe03e896530b9588f7443ce}
\pessHexLine{7fbaaeee52fd495c4771922ce2aa2a56f662edd7573b937c05f5b610ae6eb85d2c6d73c4b728f168d7f58f52dd4dede2b8eb286f0739fa617773d5d90a47c5b614ca7e62997df700f26bbb17ee6c1a6062d172d1831e1d58f42680510f1af9656037ef2682249b598d4036fcd59b3cd1b8e378eab510d5a1309505557571953af93372b2af3d7f32055e9995da5ecbfc90d6ccba969af702670c7411db09a801}
\pessHexLine{e065422f871443a8e43550980ba10c23b1436131ef5d942990cbadd214d8e5045e329e5d106c3c3efac06cfa5ad21b9c75e199770bd91f9111bf25fd4490d16bb953c42596d5eb1ee6f6401964fa8ecf5067f1461c87c21c16d471086d3ce187a7f5dc1b0f9d0edfc3226f068d38f1885f31b7001327340989c70ae10058655f4ff8c096d7042e87832e56f0c211881f62e89d54d6e8e386b638276b433e032f}
\pessHexLine{d7ecf98a0d72318eca1e068bf4a1d5db4020e269965518494c7b7fc4a1ec81408ae5d0be87417e40b88561ee652a0f0c9d08a47ddbdeb90f00614e449e6a8f3338fbc1348011a1fe60b2530ddb5fd9aba07bec9e741fb000bfb7d8612d41356e0d83988f015c8dc1da9d99057e70ddd656aea6f4d8b7d2547bcefe91b552fbdbc81f9545b31b3ec7cf0f78b427f367ae634078da83bcfaf31fe4e18a89a7fdcd}
\pessHexLine{b790ab9a092b80acda80a898edf513245bf681a03fe36f2f188b0246243a894ef0040492884ed8790ff1f369a8069dcee5cfa7fcf8589a5fe982982757c42435833199ebbf69d4e0677e48675d2f80664b506440891b33f8317ba34dbce1042692c595bfd7c4ab80acfa2c550271a0dc9faa3cee023f76cfbb3858d8c3c6b893c41d3be22e93b3b48e3a333c4eeac828f238618461e2e216156b15e60bf877d6}
\pessHexLine{8ffe2edb191ec82cd667e9c437470355573c27b4a7bf43ed54b4cf8baf2d1156adc050b2a096f8d6ea7014a9d33bbc032ed9f5236246f750169f0619db5958fa65612b2e08623cf914479a5531855c1b3ab3d9398aad855cf7b185589a8bf363ba9a3ee7b17edcc75a470f82f91ca1b3a9ff5a0796a79d70e5efeb8b6008fa5b7cbdec0e0966f3aaa08b75bed87e79a13d916d4f5ee36b10edcb10eda6ab6436}
\pessHexLine{c73b57d8753fea7a1ef3a222fdf61f71c98aba3489697f0c498037aaf02b872a7efd09abac08ded57d57fc9627775d7dcce8cfb47ac7c63fddd19557f8ca4b7566ed7d4fbd0bb7500074d836de89a2d867c8dfc43bc70bccfc5ec79bb704f52036fb831e2fdc348c5f6b7d79d992584b72732b4ab69b9ec0d4755152bc5f49150a767115de4d055ec057402ecbea89c5150bc0293be7eb1fa2f54e854a962ea9}
\pessHexLine{cccaf8a197ad91a1bfbf81dc6582a3ffd5f0a74c6e131ab46b459368e86ea0ca056808961d7b8096a94d66bf06a3bfe8e4d28729113ad04c38885c342c11f651b4986b561b597eba35261c75fe422557c802f3813b5d955bf46b0ef8e539ec555e9636e70d96a3ce3d655af9626595a5872a6d2a4fd43d4fab02120abeabdd95eb49596cca78ebae5de69b4de47eb60186f5e596691f6dd9fd63042f201b7cd7}
\pessHexLine{66bf3bb37a38512f634c6c4c393bc7c55c176c342fdb6a25aa14749286d52c6120ad5ef168358bd635bb5445dd46c7776252c8365a0fd6aa45c9af3a1c6a1d9d17cbced5040f7b4a8f385cae1725fd72395b49723a426ac0e39fe3423efe303e21b3c1faee50a0f564cb58a544862fd4a5156205e148792562d8ba34e48da8c835970efb52b25894085a5d1e3d40825437a0fff651d26eb432f34782b1f31e89}
\pessHexLine{b9d1535c1747a85733ad722e5ade038cb4cbee7848c9eb126b1d8a8904c3ca7684f72642b1dcb0d206a6a7ec5dd898ad3812baab2fc71249dc37ea6cfa71c5aeb1848fe4d5a4d143ce71167d258a8dbbb4b1abdafe62f8703ca522aed003769b9eb6061b8070924677f6ab3ffddd3f91236535aedd07cc7244a8be9f184e72329680565597cd0a001b1e09d63aba5de0908cf3978beb91e2bf50760aad983cd4}
\pessHexLine{f30370ec02fe0fdb9ba6d88d9b0be88a3e580a590dc9c507b420e0a2678e4e31b7183774f467c9d6c3707e26436e82aa1d5e8ed9ac6f8961cbf9d92ca079c2ff18bc2ef57f504b030414000000080000002100b9ae3a3095060000a31a000042000000757073747265616d2f5175616e74756d416c672f5072696d6974697665732f4d41552f4164646974696f6e2f4852532f4a6f696e506c6163656d656e74}
\pessHexLine{2e6c65616edd584b731b4510beefaf688a0312b1c7890f1c4c2955b663c0e0bc9c841c524135da6d4b437677d633b3b2158a2bc599031c7304fe0177fe897f093d8f7de82d3b4955820eb6b433f375f7d7cfd99dede8501613258623039db80bbbb777bf80c7658227c80b06fb690a6e5183428d6a8c098b4e3145ae3181324f50c17ec1e311c22ebb0da98831d7085c43823a566240bb440e86d6cf448a7072}
\pessHexLine{7c78f4e0c9118bf64b33924aefd5b2e029f22cdade89a24c26658a5124b2422a039c54785cf2dc94d97e3a648f94c8841163d4ecfefe33b69f24f44be6ec9bd327ec618ef78432137640eadde0fc8112c910d9099fc8d2dce0fc932215cbce1d4a7a9c636e343bca6399109107c27ccd0d019d224fc56b6e71969e56e8ac62cf7261b89a1c0a1597c210464ebfd87391985175f63e37a3540cd8531e1b11b353}
\pessHexLine{910fa36867fb93e8533845532aef0f52987c1a974a9331a0adea60a45b92e472c24de1422aeb3f83ea8cc7e492a7b4387024015a2308195e21167afed8671a8ad1448b987e8f2882765279010392416ba858f4ad14b93d4e07159e9179108f783e440d324f270e4f6346048818c6022f80e7897b5a2839e603da82e7a595652dff3222e044d2e15c1a52982295288421b1bb45ffcf4b54932d924cdf5fa392db}
\pessHexLine{b1d4a448818a1b7a48ffb3d238fa998bc09c67a829aab1ed82596fd336491c64051d1da456dbd839301a7325dc939f301f0b25f38cbc0e7bf050f138c5fbe4fa94615650981e5b660b855ef6cf51542831269d21c52ce381e92aa89d8ba1e3ec25b407dc74612f02fa74fcc6a3ca231da2daef769bbbd0b10e683fe9320fd373e7094106213586df17b6edf56030a1adde43308306b7605a203db803bde63b9d}
\pessHexLine{1cf13ac6086ca4b44b95bedbd2d765e637d34699e190db68dd86ef28b09cc7298cada763996ba34ac7b28b06bc2c24151bbbc5c742997b1131574a506572a00cc8a5099ec18f14718f941c2a9e4dd3e8492cc2d21e4ca718d5c02145b6196536595966fd07de81157b8f4b0a6c5f3558cc292c6cd487c5b7704f97191902b072f5bb516d8dbf5b72c95bd1ac54c2d1e6b0c27202426c2e0ad86063607736c4ad}
\pessHexLine{4f0e09ee983ac965dfd5145ce41c5b51343df98a9a4967177e80590efffda3599ba3d363245629c23890325dcca7b3ac31c829b5caaac6c537f1716dadb56d0b9c7addeefa9cacce59ee9edb02ede99a82a953961705954aa286e1a56952b8e3fbc6091f605ae1b3011153a17b1836a660b91514b2d4de81cf83c2ec8e5f84796fd01ebf65d76ea92c7a2b918b6c755b69a3ba801754516c43e9d393125ffafa}
\pessHexLine{71744985c3160f5b2f8ce2541ca83ba2ed224a96c3d1748ff195c396152bcbb51ced4a870fd42020d48fbe721d9bfacd475748bc8eda506da5547080a73814f4409135cbf26b01365cfdf25b50ed6d608242a339bac2546439bebedd41b1ca15ed466c4d5f92fe8dc425b9e703b16a22def54146b72da4f2e75999933c5bee7a776b37a648b34769686eb059ea3cd1e9b8f06b22bceb8fb13b5be1cb6eabd8cc}
\pessHexLine{2483c7b25bc3b75de2f9c28e5555fe87c29af45fa1a92b03250e4d764ac2d59bbf444ee742edb87af3b75b752d5b9101b661b3799c053ab761bcbed6562d4b15e3711e0c7e2055e6684ebea789492a4660155fef2f01065c0b7d745e8a31d3932c7b1795bbc680b55c741b36d67b7e158b0febd3ff1b1a0323812217758e013b16505158da7de1eaf77fa662ab576bb3829b15fcac9d8a9619ef31d7b5eb9980}
\pessHexLine{68e52140a2e9eae62f3e2f5a26bd0ccbe83a5967b331acdf36f63d0f2fd74a01e67a70fb084df443b5af86be500a376ef5eeae73dffb712078f9b64575164ea53ee89699d9adc6975923179a6a05d02042b66e34e56152b338876c7b67187efc08e3f5f44a75db59e5f3ec1a69158acd079d57337c6cd21bd7a59e37fb83cfbdba6e7e3479b522ad2a3fb5dce450487a1ce0fad05b357ef909a53171c138b6da}
\pessHexLine{29b3fda4ebefbefed3307a4315ba4d536b73648d5aad51005f853d3361d54a6f18b333c81b91555fe8a764cf53bedebed9b9a662ba4991f610bd0ecc6e6b65971ec98b6b33d89bd6a9ae14f6638b059f6fd45b5347aa62f3124a6d938586e86e8b8fbe35b329c6feb2da7a1d3af3ded3be1e14b96ebf09cbb97d014d632151a1dc9d35c122bce95a725df5fa7db4f755aeb518d255044e8325ec686cfdd661e7}
\pessHexLine{e145d57265dd4d75ea7de98a14460b7b685f0ff7eac0699e5dfdfa67d46a344b31785a921689d3f19e750d04039ae46cc0976eaeda946f41744ddb30a16b7da38dd3782bba46c158a0f2e6928271f69619619eb83f2b5fb3ff07504b0304140000000800000021007221a226dc0500003f1000003d000000757073747265616d2f5175616e74756d416c672f5072696d6974697665732f4d41552f4164646974}
\pessHexLine{696f6e2f4852532f4f6e6544697274792e6c65616ead57cb6edb4614ddf32b6ed18d845a4ca4a209a0c2019cd46d03382f3b691641ca8cc89134cd9043cf0c65ab69f6ed7f14e82774df4fc997f4dc198a5264294e9b682189e49dfb38f7dc076f0c927ba65e5a359b7beae57d1add1cdda2274d214fa4a8533ad29ac24347563a6917b2489353a9a570b2a0a62aa4a5a35ae47349a3f4266995cbca49128e0a}
\pessHexLine{e972ab26905215793c9f2a2de9e4febde38767c76972d4f8b9b16edcd9a2a75294c9e0469294a668b44c1255d6c67a1270e149232adf94477a963eb6aa545e2da44b1f1c3d4b8f8a0257a64a7f3c3d4b4f65de588767e999977592dc187c917c4947b96f842608506e2ae7a18a447b8c2e949f93a9e0b29d286f855d52a1ac5f12ae92e429fcb65129641b275d08a5b666212b72ea7230d1267f4db9b03838b1}
\pessHexLine{aa98415355d0c4586b2e1c396fac98c9c4547a49536b4a9297ca7955cd004bdd789a0bcda1105b72a29478eea5ade06fe70629061fc68b8455230f500a5c27786ae0bd5d450d37b476f402910e6f1d502d6a69532f2fc7c3dbdf0c86b76f1f8cbe1e0d46b76ebe4c43601d18d02f7055d6c8d0c0ab927355292fe9c2d82272e042157eee42689c8f5f8ce2731c4132110e0ab49848d81696f52e24fcfb962a43}
\pessHexLine{ac4709ad7e15016d63a99e0b2688d6e64254b90cc69d6b4a261667bf02080e8c929b49dfce34c44cc51e375e4c402b27737e94240b6155b8f346560b654d554a383aa64756e45a3e3085d4a92c6bbf4cef57c0b9b6d207cfde3259062baa6c20ba411850dd442a1b9484e21c31400114665097b094104821a77cf73bbef9d89a991525f5028c70e7a1f07d94db4af998be4791f446f47304badfa77142f83c03}
\pessHexLine{7ca0e43d65f30644001430ede7e50fc2cbb4e468288613a4897a4f1ad83f114bd3f8341700498113d45b39720cd00a265f3493b63fdeb458d3f8109ad494b2f984d3348e82f4ee8f3f69c8a157c1d04add5dc8ac628b82ab9020063ac820dda1c945b9573cb87f0530b0e479908c9e52afe76aadfc73c6bdbdb5d2d14f87fdbd7ae6e8611faf68d44f408e1229666e6428b420829ce6169d0f00e21e6c81c5d9}
\pessHexLine{cc08ed82ddb90061e6fec200b65180ac4df72197aa29e54c04b9a9b22e46fc1baa5de468bc73ebced89dacb5803e13cfb23a04f69fa44791cbc7a8c225896d46cf401dd4cb792343f595b5965c23b1b12934f45ae20ba46c7b40d729010ffa631ed98d43a52038f2a8453a83232873b8f2892447135f29dac3daabe97d9f4c7ddaa8fd6d463c6a3cb7ddb56cc80e93be2a9abc1d09acade134730ca9f3d035cb}
\pessHexLine{3a81ac1d1b09a7a42514a9391dde698d4d96591eb2b2a3885a917ffe267b412fb60239400ff13293e79996531f8fbf6c4f509bfd0dccb9fcd6b8b7140826b7eaea3a6b71fc6f998b745e518c71dacbbbde8adffdabce9e6e56ffb6b71d3932cabaa3c816d0bc52fa9d2be9f023db40a7ea4af5af758daeed04a198785e769399a7bdc234c0248b7162b6bf8a017d45c357d4355edc47f96060f3b274ceadd9ed}
\pessHexLine{a91ec5d368ca536fab7cb2ebebe7c3dd9d0ea9738ddefdfed7a74d0ab7745e96f78b4b3aec403ec142935a51cd3ae7616a5d5821008bd2313689549ceaf8277264a723d9dad086ce988b13b0d6721ae2fce792147a10d710112af420ae75dcd1e2505e08ddc8f5e6c4131bcb89955af0261977923d9911758d34ee6b6a7189db919a5e343ca6bbc6e82b99dad3b8d260eca1b165a8926247238392f5f39f24a3}
\pessHexLine{9abe967e93f1ff33b501c0e3f3462d90e5b2dcd0c83af71d967c8dc407200e22dc7d7c3a7e7cd0dbcfefebf59ea22243adbf9fc3b5eb7107eaed9c6d3bf39545cd4586c8b68058378f76b767c263bed6617fe68652154c5a6b1c2fd71b2f21ad4e70748a659a4775ac886ba66fc6c4cfd687de9c767fc7f47459cbb7918876e3f65dec397679c20b7c875977acffd9e6f9aaf1e8906c6e0f7b727f4d3ffb6a8d}
\pessHexLine{494b876eeddb11498a77b562ff2ad1a9ea746c796faaa8f43124d5e5b6e96b2b7ae72e326df0eee8790f3bbcb377338912e9f0a0fd335a31730fbcdb9ef6e25007cc5b317e14b39304cc0c5f1f7c0dfb17504b030414000000080000002100e5b9472515080000031a000042000000757073747265616d2f5175616e74756d416c672f5072696d6974697665732f4d41552f4164646974696f6e2f4852532f4f}
\pessHexLine{6e6544697274792f426173652e6c65616eb558dd8edcb615bed7539ca208a04166687b03f8628d0db0deacdb053671bc8ee120c65ae0489c191612a952d4cc4e83dc374fd0cbf4a240db27e87dfb267e929c43521a8d46da5927e9459c59893afcce77bef3433e9a4517badc1ab95c5988d3099c3c3e790aafea4c5c0b5e3238cf73702f2b30a212662d3216dd885cf04a6450ab4c18382f79ba1270c21e432e}
\pessHexLine{53a12a01bc824c54a991735c2515587cbf90b980ebab8bcbaf5e5fb2e8bcb62b6daad3762ff846f0229a3d8aa24267752ea24816a53616384278557365ebe23c5fb2af8d2ca4956b51b12fcfdfb0f32cc3bfb4627fbc79cdde6a939d1b695785b0321d3170a1f1b112ca56ec52a53a438f9e4bfb076ed12219c005aab2b8fc5b6d464cbcb132675f71cb5ec83b91bd95995d1d5bf95c2a6eb6ac832e7a34fb5d}
\pessHexLine{f47bf84e183d9b4bfc526580b8dcef39d25b815e38e2d033243fad4d857e46d137f848dc596114cf915bfcb1e0a90059b9c51aa325e9cd065d7136c51d4f6dbe25db904963b7803bb0e88536b021e415700b85ae2cad984285c14d2d86ed5b581227808ee5a240be200dc4000fa493fd08b5b016b8375ae1064d1bf493b64075585da332320688995461109f422804b4f5c83bfb2ca2874ba18441f0e4b2dbcd}
\pessHexLine{d4a9df28af34282132ef65ca0d6d6264b614cec9606d2da215cf172dc00adea1a9274fa750f2521866c5dde9c96727b393a78f6f99139be285a84a22b013b5beb0709946a914656df91c555c09872a8ad6dc48f7e47ba1d6d268e5783a859786a7b9f812c59533519476cbae2850a51196d3973f44912e8502af8a6b3e17b9d3a2544bff22281385c94899af4be10433232607622c313f29bead2e768106f492}
\pessHexLine{cfe746ace1a5125fd0f31bb194152eac20760a40c028d1099c9ec10b4cd6f804de7b694ce07f7f83e75ae77eef4b5292dbf491b72f02e6673e288d3c508a1c882eccf899958540f60df28c5b3a389958105a87a571bb0f65881a880f3d08384fcf2280d2e80ce285545719864122c0f076deba7085150bf9a5f794aa33a930a62df2592b6c7c82424eed01de97b5a52fbeefa0fd010b67e3fa699fc109e20288}
\pessHexLine{f1ad15248c5107c65e79d7624446c56947b2b3c89e4cc38f938977d02da2ec0b55d765ff40bd38708c3e44b9f5e2109329ef540b74a74d880fc2d88fc7b55858b7722c2c8e9ece4b5aec21c46fa5119886d8782a964b6b7371a932c9153d271f27935d4e1c2a7f0a9b954c57a44625d6d8a72c374b41956dee2b10d51dec581536823e1987447ca4db37d433eff3dbfd830b22ac9f45c16165aa97fb914810ec}
\pessHexLine{b1683c545c7e5d3fd4de3611c9682f6fe6ac51165bf31c0b66e5dca04a827f5389986fd15abae20a4befd0d2bdb0e1779472770f09a6dbe00c12346f36f06ec84cd2fff2368a4a23d704dcf3b8f1be554926ab3f69947b9f420ef37d41c72b45e471f8f0e3df617e842c3e611b024c6bc7f80c4b1aaa1083d1b0c25f2b6a94ab402326f2d29c9b2541719eaf76b47a43337882fff1404bf7d9dc3dc3864bc6f0}
\pessHexLine{335e96d855d18ff63719c594c0bf752196bccf924b92518a0e73fea87e0e496917fcb67434426c08d991d07394d29932dc15c4f15c66fefd5842774af0879ffe3548c0879ffeedcbd0b5b46e786906a776920af566af23b6757c8173d8c03c745892f0a91b52fbd1baa7f784c05d6335807860a418f53b54b21e4dec4e9b66380e505a86035f0d98e800fbd7462f7108f878f46f94c4cabdbd9026ad91739ccf}
\pessHexLine{b41ba209012b68c4023f63b9d528d357358ae49a6f756d59ca717293294665cc5516fe67751800db224e703d75c3169349d8b823fa3648decbc6bbd0a8cead0bb5dd68df7cfcfc3dc5a311fa2800e975d35cf8b3338c4895ca4c34a3bcd3c641dba0bd132cfbe5413ad356a701d1871fff014f26bfc9c4e2d6d1869ea4a31cb40da6374bed8f34fd16738f065f3b67c724d86e97b45511359885b2f8dfff8467}
\pessHexLine{fbc73846fd23117f4ef422090d0dff729efac28542707ff9e26504cf08f01190d4ca133f7e34221d45dd6c405351ad40a3600c957638fb7ca0b9798afd222adbb830f0ec8c040e8f75fe04ce9a3d1f3624bc7fdf021e1a1326ae2c1339ce2c75f3e1f9663a32f7dcee1bf064fbb6b46b008fbd54fc5bfa896f64756d9f8556b0fb12ab047e19c79d71053eddf360029fc02e050ec69e869e262f866d8c4e4b0d}
\pessHexLine{09a4b546558829c14290947a731b965478d486778d1bb71d072a2a4b1fb7f730e483654723d9f761e546ebdd95c6ee46a3750d0b17a51026c167fbae0d7ea5b8c531ef824ef47eb53fb2b8e8333c84e1213ea60886dfc4c58455dba2f059ec573f2401f5dc5f60b9dc76c9982871341f07061a887bf35378ecf3ae3d9220ae1a1976e5370ddd0b9dcae55fb036b6c57d8344b8f3fbeef2a43dc2d09d9bd5866e}
\pessHexLine{50462b7e6bf15756fdc16ecb6e5aeb6313523cd4e4fbddcf93dcb92369681f690561fe687ca30693b809d197fc23fd787f5a1defc96ed960070d45cf45ae85d485dfb90fc1b3a5f2b777282fc9f359264ab74dad6c7b87b79b05c9a69b0fef8d69a56b93fe9259ef21e1600ef285ae883d947ca754f4f3a8f906e1e1014c12a49d995ca82589ebafffec87f3fecd795e2301d925a1f8c291e55a5d422d0e55fa}
\pessHexLine{2be1f4e687f86326b9213f06b573c821c26f88f8ff6d798cb9f6f0dc4190b44813423a85fd770726931a4b0055625fb30f704d8f1e0b121f895b9f25cf5bc5834ed3badcb6f7cd7bf7d5fe268e269ca9ab897bf7579d3b47bafa95e12271387b7677e2bd63df7e820c9e03da73e5a778daec08fb979d29aa2d5693e22abbeb689a6867c64bb3dd6ad766db5b6f6d7c7f338bbcdbe8068124bb8d3a36a348a8cc}
\pessHexLine{fd73efddf6cf504b0304140000000800000021008c18e5b124070000c919000043000000757073747265616d2f5175616e74756d416c672f5072696d6974697665732f4d41552f4164646974696f6e2f4852532f4f6e6544697274792f47617465732e6c65616ed558dd6e1b4514bedfa738881b9b3a9bc6952a612995d2506851dab44eab5e446135de3db607edee98995d2786227185e08e87e01db8e751fa}
\pessHexLine{249cf9d9f1fe38761c8444418ac07be6cc99ef7cdf3967e6f02038158b95e4b37901bdb80fc387c3c7f0a64cf00cd92284933405f351814485728949188c3145a63081324f50c2c982c5738461f810521e63ae10988204552cf984ac780e057d9ff214e1ecc5e9b35717cfc2e0a42ce642aa91df0bde22cb8283c320c84452a618043c5b085900a310de942c2fcaec249d85af25cf78c197a8c29727efc29324}
\pessHexLine{a1ff1379f87c7c119ee7f81597c52a1ca312a58c51ddc3c918e3522afa167ec30af2101c1e7c167c0e67bc40c952201382c29900732b61666dc7583077de89e4c98c2cf20426a298af17a52b58a42c2664e2394f13024d11bcc2ae128436cf699f6b2193402f163942a24f05135e84f0768e5c42ce74f4804bcc692d93488b05012fa6c60b8b8bd2c51a8b5c15b28c759403e3b0301e98f94567b510f4c72cb3}
\pessHexLine{db2c595aa28e87bccb15a56f51167049be8e1e0f60c11628c3026f46c347c383e1e38757a1495ace32544404acc3dcc696cc441e8b8c1cb209b141a1092208964c72f3cb4f982fb9147946e782119c4b16a7f852249886982d28b32f724ac34212cc7ae5cf41201698c333f29a60f29417a09376b1c058e7ed40a3d54984415d623e80ef05cf31d908bd31afc14e674c70ba4ee245810bc30fe85df384bc8ee0}
\pessHexLine{152bfaa4218d3733d17f4d4ce80de13b3016fd7e00f44f2f15d776e18838a5487555c4d0138ebfe6383c9f19e3f7c6bd735139999326efee455bb7dcc0c838dab9d62d80d131d96bbcecaee6671b4acf63f2d4005d33a08f6a91f2e2bd06d47a820a9f7e78040f1e18170074cc539d158768ebd4dd034005627fed43dbece7c483d8b764797643a2a889dbcab392b802aa25a45d3456d3324d0f2c51aa123015}
\pessHexLine{d2f028759542ebda1027c52c6330976adc614fa4e8bf3e510af9584e6c2919c1c7df7e018abcc001e87319af3e56f3018e5db6aa1dcecb4297971d44316b6b716fdd717db0fb6f396c6c69fd5039721ec638a38d50aa6aa115938fa0b7a14cd814fbd47a58d624dc1eae5fe9823986c98a2ce5355c76771b68b67d5ba9d590ec8a8c153198fc12892fab5823b6a0029a0c1af4ac09d9ac1d9890c8e2acae53fb}
\pessHexLine{49fffcbc213df7bb27c600d629d351d08e14c16b2992106f0afae1efbf9ca85cd0913f50e4c5d582cf80101ed9c5729aaeab3da5132515f55a6ba4761173a5fb6ea3ccbbbe301529854a2b26f67b712d7c8bd8295fb7cb27dd03eec7d630a399ad67ce0fb637f73d753b3d81923d932cbb5357e887c6e95ba987095fddc1c7b06163dd05d6a16d8a6c2fb9d8a4b604a311d69e770ac6aebe4532eee306d1549b}
\pessHexLine{1a2257c3a61bf3f87a8453a6cde871d620a7cc9ca2472a9aae0f0a9ea18752f9a1a522c3bef3cabd66043e856842b703f26737faf8fb9f70a4959507f5b2f6946c36718d8c3055686c7712b3e25beb849dd6bf9d70b778e9cc0bdb3b463fa09c653c37836944c5c4ce4809c6926e4b8453641848a98b6682a5ca12842d6dc519c1d020e592a3e90a22c3193366532e953dec07572a7bc4a00b1d4de436f0d890}
\pessHexLine{b7bea98c77361ed6c71f8aefc08efc55ed1d10ffe2b434a9b6d70573447fd79034204b463785daf5a15938cfebc0de6fe4d9bb053793d9a48d6fb5776cb23c4facfa9c9f52a753471e922e0565d61b44c6c68cc61fc01107f81c8e9f38924d56516cf0ef6ac459e8864655aa11ff80b02d30c21fa214a785597be50ba3ef9de735695994ad77b355f36877dacbbe0a34373384ad58a401ba955abd8ac1fd6ea4}
\pessHexLine{b70dc2adb61341e4d7120708c78eb4ab5d6948bc9bcabda78ebcbdabe12ea53b0cfdcc8137641dd3e5b351a8a57d0bb0b76857c9b3322db8355e5502d2b774fb5c41938ae993dbd463fac4a9d014dfb79057af22af85484331b53ad92e948dcdf6b85d309bed7dbd781debff594903689d63934d8d3df50ee657b8cc9991da1ffb6a4f990db64e99f51836a4d20f265bbed53cbccb794145fb94cbb8e44565b7}
\pessHexLine{1ebd74649d83fc4bfd6b10b68b78003ba4b98e8468b68c244d40c74f1ae87692b8a98ce9056dacebc7ad5d27dc6dc10958bff3d1d625e9812b5bd0dcbd22c57c46113b51534910fa89b4fb08d094b35bb5b79677c8d6b93dde43a361cca8dad507e58fbffeb1a5fef8f9f87203e16a08bab7c8ea55a406a02248d594bbc747523e6a92a2b96fcc9824f1673c36e511f325a66281bb918c26e43af9aff05c4f68}
\pessHexLine{5f40efd197f45797ae98c2a5f1cd7e780047cdebc62d816af83a9ddba21b1978dc495a036fb7e73862ba02641ea93033b752cb43bd45e369f3d0ce69e492c6b6782b3b497429fff11e8f9cc23cdcaae6136ebffdbcebacda8fba2e25ad0a35f6b1dc7201a9ba52ad1443ef4d49d3e9195b8952133c17398f0986a85fedbd23f17da845dc6e7bada1d15d802acc4c3da56f33a98b8b9e65e8dfdee669b83d9ed6}
\pessHexLine{370d4813e6cfd697f57f00504b030414000000080000002100e36bb5f4420700009c1d000047000000757073747265616d2f5175616e74756d416c672f5072696d6974697665732f4d41552f4164646974696f6e2f4852532f4f6e6544697274792f5265736f75726365732e6c65616ee559cd6edb4610bef329a6e8a1522331b1da06880117b01db70d90a489ed220502975e912369517297d95dca56d17381}
\pessHexLine{5efb0c3df6de7b1e254fd2d91f4a14655b92631f82e6603bfb333b7fdf37b3cb87fde8509633c5c713039db40b834783c7f0bacaf039b23286fd3c0737a941a14635c52c8e8e3147a631834a64a860bf64e90461103f829ca7283402d390a14e151fd22a2ec0d0fc88e708cf9f1d1ebd3c398aa3fdca4ca4d2bbf3b3e0145911f51f465121b32ac728e245299501462abcae983055b19f8fe3578a17dcf029ea}
\pessHexLine{f8c5fe4ff17e96d1ffa4887f383e897f14f8942b33bbc5d603c5b331c6c7a865a552d4b710718c69a5148a140f2479e623f48f0fc8bdd7ec3f94342c50181d1f8954661490036ebe678604be912aa305421b5afeb35451f4b0ff59f439ccad023972b160a9a9580e24a79fd903814e87346c04965158a3e8688a6a4661afad8221e6f202b88652494a04182959c0b90c4abf5272ac58711ec3299d3074fe844a}
\pessHexLine{932b1b27960aa75c563a9f0149e7234e6204b3ee00924d2362dca38449f32aa33f8153dee5dca06279342213faa772349239b7ba1a25f31cb3fe984c07bc2c99d0d68ff05282b7b65fb292d2d3cdcf6de33ad2d5501b6e2a634d908a1cc268bc28732cc8adcc4603de9243761ef7c089880d5eee0e769ef40783c7bdc1d7df9cc59135112fc9a8867f348cad1dc64d9504056ea02aad0a43970fe7173c3313f8}
\pessHexLine{123a5f3da19f692ec730003ff80076bae7140f30d2909b706a030c4c588c71d3cf2ae5f5220872f24586a599f4682f6db5e7fd864abad536a25ee290524807575ad05a640956a026b46233a1da5948cb2425565156860d09b21a533b1545b2440121e728e5629b732725a651542a3eb55e260f16cc9d9cf8a02629594ec4e255da8597cc748966ea60ecc277440e9d01fce2ddd0ed4640ff3a2399569a66ebbc}
\pessHexLine{8d8fac3fa013bff36a132d8da522e30bab434c848139c4589466d6edc2ae1352ef7d25651e7b35bcd84e9db01664216943146ac5bab10bc0a1d406f69c3452aa61b9c359bd9840fb4c64dcc67fb13f4731b6b10e9b693b1f91fe2e17634da99de3eb6ac8cd8a91f30db0a9b97bc12eca03013b8039f1ef23f2c21e0c67244d5dc0db2b2cee5910db3f9e736d1267ae0f5682ef125d157ee845951bee53797646}
\pessHexLine{c286b32475796583b989395b1a4147bcff173481715969476f3d6887e052aa9aedfc8ae0bdef2ae17236b6699c6438eac18a3961c8fa211072bddb5932a7e9382c6b8dfafc3e95bfa2e8c1e4ecd3559c4a441f8e1c95f9a9bedb475826fe564dfa0fb5032f69c872a79bd296f2422ac54024e33960a2745dcc92059636e78100e24eabb86c8053c2995ff4e1cfbf090e0e15db413e087240eacc8df40dc2f2e6}
\pessHexLine{4e4753508c0d6950bc216fa7a9dd830511b44dea50e17be3c40511772375425ddbe662074db135752cd06e299da2d470ac4f7812304df28986bd6f9788266871e6f4b313545ed0324b8e23e3c551996f0f9ddd52a8ef5e97a536c6fc065fad292f8feb889e182c1bc9b99c0f904012b0e1daa0d0a48466827cc885fd939a110a9f235fd0545d439fd30f8868c0e71a707c0275f223b1f769d5cd26f8af734df3}
\pessHexLine{ac3be7874d0ebd170ab9d5c177c03216c957968bb38d28c8d55c29e842f1f64a42a991bfda95b600df6e409664aed089d57ad563095d9d7a70f5f852a9f535d6cdf588240ce3c2de77a8af47ba53bb6a2bec22621edb0ad0d5b96f78d1b8c74c583ebaa9de6ecd285b57dc386514e3bb86fe3d145fafe8bd54e0f5a26f0f102f7b23943889091f85f4f509df692cb77d4fa2e6af00ed98ae42c9359c1abd12cd}
\pessHexLine{ec9db2bc62b6fbf319ec2ea27567e80ae0bc3d341385d8a713c658b78af67a7e65ca7a31db963fa6351f8b5bd63ff8f0c75ffea08d133f98ee0e79ea340e1adc41ef799dec8df1d0a4e9b5e97bad255ba0e4fe0f6c6367d31307379ef87fea6e3dae563bdb3ab99a0dae7d51e353ce723028b454302291f48b6bd0f8ae2237dab9092a52434bf72e15e04fb32cd7f5139f7fbbba09e8d682f0c2751ff56935f2}
\pessHexLine{9d5125c868f2f84e77f1a0b365a5abf3868bac7297f4b0a1b26da9d53fd64649314ee60b12b7c641f377a8c3c027a44750a14deae159ef9a627e1676cdd9debfffb92c0853b721ffc162ef84d115679261aad04162cfaa72e28eab07ebfd9de10c648163b64065b0e67899a4da21ef35504cbe58a9bdf3e3e39d35bcd296b4526a17a2066b08235437fbaa2baa02154f29919b2fdff601d72281fb2ddc95c0f0}
\pessHexLine{fccae7a99f729556dc7ca19bfdddfa2e2df1e2efbd57b3d4b6fc066db376e51d7a9ee9ac2ca91720a50f58cec80dd9e20b875739dc422bd1a61842da96ca753d3b72fbac1f967a5eae37445701a6e1c46b18b7a6c6f5ad68e21b50fad53cb3ad93b990cb2a79cc8412f2fe9fa506c039d2c36463f557a83d1ce0bfa77848b621d6cc25527f93fed889f69acd533ff46fe1d305a50573bd134f43fedb7ce0c400}
\pessHexLine{46363f22f94f128d7a7023f5df5faaafa17d8a48e08b6d207025432fc8cc46685e7a6f80f6b2b65144973cf7e3c6ef30ff01504b0304140000000800000021008a593c4c790400000c0c000044000000757073747265616d2f5175616e74756d416c672f5072696d6974697665732f4d41552f4164646974696f6e2f4852532f526563757272656e6365426f756e642e6c65616ea556cd8edb3610beeb29a6e8}
\pessHexLine{a172626b771560811a7001374dd1009ba0d9dd2087852b50146d11a04495a4d671d0434f457bcd33e41d7aefa3ec9374484ab27eb69b0dea832d9133dffc7cdf903e5904cf6575507c971b08e90ce2d3f81cded419bb60a48a602d04b84d0d8a69a66e591605974c30a2590675993105eb8ad09c411c9d82e094959a01d190314d154fd18a9760707fcb05838b97cf5fbcbe7a1105ebdae452e965170bae1929}
\pessHexLine{82c549101432ab050b025e5452192098c29b9a94a62ed66217fdac78c10dbf653a7ab57e1badb30cdf6419fd7479155d55829bd6ef1531b9e069f40331247a4d4c742177e3bd6b420da7d1252f774170b2f82af81ade5615d6944aac0db652b9d4d97bb4038c002911a4a4589462b4568ae173105ce75cc3af3ec5c5563106821505f1201a089475c114a744f4dc40fab620724d4440191798c5c956480caa6d}
\pessHexLine{21708311cfcee750114c2932ecfd327e162fe2f3d34d042f1d231d58a558c1b1f145ad4d90da778954c156c9a2a9006d0dae50ae688dd829c3e298db43626b618092121cc3963d12e0aaac154253591a8559da98c8a551480f651a4ad98161c61ca55031fc2a0d74ae7b6e4aa675e4682d49c1344a85f5d91c53685958c01ac1cb458a1a43dcaa3620a4c6888e0671c0ce6156be5f0b217744719317d8f35b26}
\pessHexLine{acd838b64610b5431a7322b61160744f48aeb4934842d10dc23dcf4c0e4b4071cc20b44f31dcfdf509dcfa0c9601e0c72ac799c77e1d56fda550c8fd3bb7dc383d853358ae203da0734eb099b9355c1e9d12b94dcc5e26380c616a37628c5dda8706214c0f383c94676c0639a2a83ddce85cee9bf04f31ea0283acbaf7338c06b2603bb201625c4074f39a752faea7d79dd62ca3da20058b23655e703d41e556}
\pessHexLine{0425a2e006e59681a6cf9c7a5d0fdbfa7d3317971d42e2ac5c0b432ab5c1ee0e1b7ef7c747f811e90a63f8a5adddaed94defe604b084bb3f7ff7fbf3a664cbd199b3b55b6d35737061bc49bbd8e3d3636ac3aa21668ff329a67382ff447ef62d3c6979684c1be38930c2d0f5f89d5459bbd442cda2b3897b8e87eee3fde356ad5d5d8f6d0be61fba2a263a4761cd3a29bbb9f71bee0d8f003bb28d69ad71141d}
\pessHexLine{8246b37297740689b3714ebf41530b701ca2ef9a7a3d709b57b3981e124aecc4e78d047abc3726fffcdd8c973fa96d9ed6d41b7ab7112880c6d39fe0e98147c84d7f1cdd05870399d883c5f9ce5d31452d920f4c49ff669f129265f30e0f3a2b74dc345dc88fbaef6589133f3c5e7c67fdd87680de16875f3157f7ea7862b58bba2d1111477ea838eb82dd9d88afc344a53d2cc411a695610b3a91e41135fe8c}
\pessHexLine{3c47a87e0857e07e8ff54c19eb9da0835377928aedeb43c7f2723562cd715fc8527af61d68773b10bca6b83934ce517c6f5bbec19c4679dc374cd35cdd6061c2bd8ce05148f7dc35f75466f5885af63f5b0389bb519cd0669da9bd5486b7e19186cdf1282282f6d0bfe814f49f61ca8faf6a8cf33fda331d33c09eac06598f9d716542db93514a5f9480b2ff3087f18785849f6f49ff3c3e7e064c3afb44d7c5}
\pessHexLine{6668e3fedfe255ffe05faf7f01504b0304140000000800000021005234c04b4d030000b90a000049000000757073747265616d2f5175616e74756d416c672f5072696d6974697665732f4d41552f4164646974696f6e2f4852532f5265637572736976652f41726974686d657469632e6c65616eb556db6ed430107df7570c42480974531a2e0f2bf52142204050415bc4032a2b37995d1b3976643bddee27f0}
\pessHexLine{1f7c195fc2d8d9847455765ba079dad8733967e6cc64f727ec856956562e8487a44c217f9c3f878f6d85ef903719144a41bc7460d1a1bdc02a63c7a8903baca0d5155a281a5e0a843c7b0c4a96a81d027750a12bad3c272ba9c1d3fd5c2a84776f5ebc3c3a7999b1a2f5c258371d72c129f29a4df619ab4dd52a644cd68db11e3841f8d872eddbba508bec8395b5f4f2025df6bef8941555456f4667af8f4fb2}
\pessHexLine{cfc65685955ed4e865f917014e1a253d63fb937bec3e1c134987f539c10ef8f192971ec88a2a51b6d65104e043b2509e5691ef299936d65ca086925bbb9acca5751e0457f3095fe70259a1f6d2af403af0966b178052a9bcb0a65d88908f51b6962b28512aa917fb73658c85253104175066702ac81b9de7e74a3a812ea21c21721e1ba6112b0abc14018fa182380a162d7fb328a52d5b492dfe42ec0e9eef41}
\pessHexLine{c31bb499c7cb69fe249fe44f9f9d65b1339ad7e8a8db38aee7661143f92654bc6f46ea3e975f9a71d5d6d60e561255e50898261ada0f37c07df433a43da9a90a4b59799101815058d71c84756f29fe6c083a1b5c93680b5338e23e254df7b1a56e5a4fc7af488f490e5fbb98690a5306f404b8413fdd713c0a4f4271e37192c4b2ff364907d8697670dd754c48777b4330801b45cb470e8440ce69984a924c07}
\pessHexLine{5b99e5e7c8b0e3f9f3fb8f6dc9b30baadea32b0163d0ad6c8253bae1e38382a42e2dd6a4dd3f9158a7cd379c51d152d8624e5d381c6ab3d9b143385f513cc1493a829a37bd31df6bcaf5701b8ce87cd8bdc6df7d6e0047cb8483d16a055f7af191458b67d0c69122d40b5bd845d057f44d7ab3986e9dbecb34b08954af27b4d18e5b731ac9694dab3fb91b6643be815c3f87017122e82332c6fc68834410c030}
\pessHexLine{94237431391cc4df312c5d51fab8a867d178e6da7a34b4a6c6051f3004f36bf1179dd866b497e94b00c9269a4dc0dd386c11de8e1eee70cf77b430a42f05d78b30467729ff74f04e6e21cabf96250dfe832b316e2214f69f1673bab35ab7fc0c8cd7de1daceddb2eed7f58d9bb177644489fe930757649ab43eabdf542db5bcffe597fcf9b86b64b183fbcf4bdfd95554387ddff2b91b9555d3386badafa27e3}
\pessHexLine{17504b030414000000080000002100ce5cc5231d0700009c19000044000000757073747265616d2f5175616e74756d416c672f5072696d6974697665732f4d41552f4164646974696f6e2f4852532f5265637572736976652f47617465732e6c65616ebd58db72db36107de7576ca70f9566643a5667f2a0d69db15de736cecd71270f9954039390880e44b200685993e6257dea17f431afed77f44ffc25ddc5}
\pessHexLine{8522254a8e2f6d2e1e9a582c16670f0e76b9bb131d15e542896966a097f461f860f8105e57293fe1ac8ce1404ab0831a14d75c5df0348e4eb9e44cf314aa3ce50a0e4a96641c86f1039022e1b9e6c034a45c274a9ca395c8c1e0f844480e274f8f8e5fbc398ea383ca6485d2a37a2d38e36c16edec46d1ac482bc9a348ccca42196018c2eb8ae5a69a1dc869fc4a899930e282ebf8f9c14ff1419ae26f451e3f}
\pessHexLine{397d139ff2a4521ac7e25792257cc673730b2fcf0a915f37ffa8c0d7398eebf8384f8a14613914e63133e8f075752e4cbdc02d1cbc158adf2580479594f5fcd8be8ba2dd9dafa2afe14418ae988429be8432d8c0a45036472a00080804249990a9e279149de1989917f51b34ac30cd3445b319875428b300dc760c682a94f32f85b6bc310c2950660b2d1226a30ce9b42b8b399943a1884126534535cd9cbf52}
\pessHexLine{e27b96a7f00be66100ba0089ce1424456e542125320a1fb551554229d351c272e097254d21072c3115ee5017954ab80d44c33bdccedec30194ace42a36fc7234fc76b8337cf8e07d6c2997e32634d29837215e25069a1508f5acac0c3b472e6b6e0388a2a244447c1630094088bf2979028722676a71c2ceb9b4c3229f4651a9c405a193f209200c4704e963dc7f89a3d02360082118c10b66fa308a00ff1c2a}
\pessHexLine{914ef9299f22a25c69e83d42447b43f8993cf4fb6ec6d51fbf43fd9edef4e19f3fe165ce7fa4ec2c27d312a37df4db3bb76eebc5c3dafdd82896e32ac7bf56e2222e55911e685d2430a6bffdee2dd484dbb487162ba1475ea13711f9d3147f17481f1772aff00107c4dc16ad8b3ae4e6989f6777d4667e31c10d30f956a426b3b1f7d6f05eceafc79c793d10b965172883c43fb8fafc17fec3e1b7c8dd81b5a1}
\pessHexLine{a7abcf7f0fdc31c0271f2c202d918d3544474c9ba7289997636ec9522f02de5dedcd79ead3a9dd01bb214b6db2b747f01bcc62e3246b9867a4aeeea8d1bec8da7a9ea3b71890e32dbad9396b79ea395f2354098d19aa69bc212521b1abd69b52e473e456896728f9f524cbb1537709ad51a2df2763978775b62d496be58c3c3ad8ce9a80912a682872b9c01f20e8799e5b7020e886ce98e26953ca1035c96733}
\pessHexLine{0699d2274de8c67890ca35fc5c8437c4d04dd2868ed3e88bce79809d62708bb4d35a476523e983f3bdef3929398a6e6550c3301b4b1f2e6a1747bc17ef0ddcb478581fbc9e9bb51cdac3c181f7858fe4ee7c81d66a0eef5a110d568e659d2787e37b9c93642c9ff26de733d68bd92c8015367e732685dd6c5cc86d0ea1de87b1df4c586f5cbba690d54476f00c0f26dd108832077e61f949910a8db592db648a}
\pessHexLine{282d6fde6d24b3f3f5fdd00c07144ba49df2d23e3d470192814bdb29e41076dbf16e089f06fa2b63810a1a6b97353250c4346b8cff891ab9bd4563826d8c22f57e55f46c20ddaac7307bfef4e24d9b50b965636f891ecdbf1fd5f31cba47d913582c2bf35ca429aa778baf2e6d4be1aba7282ea99ed87c79f797b474ee917201144744535458b05b22ae01ecab27176c8b9c4f5a38de8b04360fe51d357025cb}
\pessHexLine{f72182c30e116c0864d0c34e1174177f2d55e36bb3d640ee861cf18ae56ab6102856c85375a0a65b6abc5a505ba23adebe5cc06883d7a09e8d1ad1f1a7e9d5091b7c38e113037e21a7d823385b94fca38dea83a4e151570d0d34f3237c507e52978975e83cf5666e8d6e4317809701b459d2d556a8360abb50e0e97621ed4e9b8f606a13d5124bafa32b2f038d126cb3b56ba6beffee87f69dd33ab677b87456}
\pessHexLine{cef5fddc3a412aaf416bfba9bdf5bd836d66621718a3f9ad85b7c3bd3f2f747bd9b1fa5c876d6e3c6eb69a70015d1f3ffd1179ea1adc50e10b93f9a1df201712f61d1fc22bea891d5314a7e46768501fef20484116ae3e7d72f7b09dd5eb389ddd277f19aac8da6d2035ebcb2e766e7ba856fbb7de873a23ea5ab74abeebc7ac3111cab6488d572e2bcb4ef588b6887a469f116c2be5cd7c33abf844c26151c8}
\pessHexLine{fe7afc8deeb463032bfdebca75df5b89743dd0fa12593b2ccd8d5cd7c1b6700e4bb95802c2cd453bbad7b9ed5b37b4aad6ff5a9fead0e8ad834abefabe596d5d402b97d0a4cac3858bb4dd8440ec97f3ad860fb206ce7b45c9a22f7463f7a1c88566e30895cff16559f88f5355eead5ccc2643cfaed9a05559bea83f4b057a034b6d44da20d5a7bcae222deeeeee6b7263bb2cde9c231babcb0d9079d63424a5}
\pessHexLine{4d640f6c476b4c765419fa82dadd187489ccacfe137a05de7b7863caf04dcec95191b707eb62bbbe519e05ac7c91f8df02d6ae1e37c8cc7ac1b84ca80bef1685e2fa79f0e5e17ae148ab2d0d61d94b77f7cf75705fd03bdb26cb7ed978d7b62583415bd8065bf4653cf5b2d2ea6e2997940af769698517f6eb2d922867b6f572a5c3262e84c2e2ff60c3f6aaa33bf577ec721b29bbbec3e5796a7f6cfddcfc2f}
\pessHexLine{504b0304140000000800000021005393b418f70700007c26000048000000757073747265616d2f5175616e74756d416c672f5072696d6974697665732f4d41552f4164646974696f6e2f4852532f5265637572736976652f506c6163656d656e742e6c65616eed5a4f731b3514bfefa7780c07bc34511b33d343983093860099495b9ab670604a46de95bd1a76a545d23a090c57863307ae3d029f00ce7c947c}
\pessHexLine{129ea4fd6b7bd77602a430783a8dbd92dedfdffbe327dfdf0d8e647ea5f82c31308a42183f183f846745cc4e19cd091ca629b8450d8a69a6e62c26c1194b19d52c8642c44cc1614ea384c1983c8094474c68065443cc74a4f80477710106d7a73c65707a7274fce4f931090e0b9348a5f76b5ef082d12cd8bd1f04998c8b940501cf72a90c5014e159418529b2c374463e553ce386cf99268f0f5f92c338c64f}
\pessHexLine{52904fce9e93a7827dc895b9228f50bc1b9c7fa4783c63e4945ec9c2f49c3f92f8583061343916918cd1208fb8f9981a2478c668cabfa1965eef69c59c74e4a5e086aaab23aea2821ba421f013f99cc726a9ce3ea62649f984bca091e11139e3621604f777df0ade863356a099ad59511688add230e1c82e52526bb7602e24fa2c2a94466501d5830885d141708cee8228e1690c91e78ec7d0c15200b77f2e04}
\pessHexLine{5c48150315b123a46966bd2768da3022706274a0f92445a1fc76aef10442c2c802e18047110952c11469e39f2f5080bd873b90d39c2962d8e5fef8bdf1eef8e18357045e242c3057399ec9159bf24bc739e3718c8089a4d046159686863ca551a93582d24954afa3cdad06882a743dbbe4da58c9a69ca5b17e1f848454ce385a002654a3a828455618ea8f292493e5f861c2538e0a5666e13ae0c228c4636471}
\pessHexLine{6fc129d0183ab762b4bcba0824dc268525891c26a884664ebe209853c5dd936f99987325458640827d78aa6894b2c788a694b02c47049f08c3149ac38bf85d10e48acf116490b22ca3a8ccc591f5a0c30b8cf0232418a648ea093521ec0780af9107d5299db0d461152d42d091273172b57ada2321b97034eec14896e153edb55caae5034711694e5c8cb4b774c8ec1fc0e40af746091533e685bae705bc077b}
\pessHexLine{211c548fca27b855666c462db077e104930702df7a18458f6c98fafd0e611336c5f071abf6b4833001f44acca61e1ba7a559962ce2ed912b395334c367dde8c3343743449924b3714c32eb07f08ea8d47e5620ea7d62201145f73a2c0d992c24469618a91cf257711df6418b31ba2358648b84b439aa88390e0d8a5aa0aaa97adb2d1091a226e151f6bc9862e856826f83bcd22b611fc68f50de13ac3497e7cc}
\pessHexLine{25dc1ee7e2c3cf2d4af6e123ac38a3317ce99c11c2c86e5d5c7202e09acf68fbf048ca74b59b9cbd1a3339494a3561d8666ec34a53a0caf18646aa29410fda425299a5d273a736c68ecfd8216aba3e802b32cde18a6058d1a9c39be6797a65ad49d8a569c27da54a13346d45dc93217344f1bd5220eb8d3d78174aae7ecd3d6db2c6bbb5286ef9a03fbd6dc86cb4cccd32ebf2b1b6d7588bb1aea0b25fe4f2e2}
\pessHexLine{9cc66816fb065df10a97555993776d1173249a926bcbadad68ae6df235b9c965b6c4e11296b57249275461056c55584c6c3e1012a53f6d67b773e5fa0c3cb894f847ae1e525754ba6170c719d0b34f9618973d93d56525a52a3b9452b4cb667de06961b0d242a57ad813c70da7be1040fb74aa486ddd2a45b5f95776991602902fa6ad830f307810212ed7d48e706b648fecedd46fc761f57e8cc25e244cb12a}
\pessHexLine{a6ca1c179f7fc54c1d6d0e67d887c0f5eb5ff0df527c5ebffeb58c507ce7f6271401a850322431eab103e6f055a93b6553c779a3ec04e8e425b99be4379091dca61495d4b250113b11d685c8f6895499932ffe8cd9ae8f7408ae46613b476ed7f4b44ec2309643e21ac7e3af0b3e27fa2acbd632bd5992bf5d9a5f346b191affdb75ad5d3b5bbbd05d0ae91eb3bba0e316c8b665c154b7ba3980eb9f7eefa0fe}
\pessHexLine{a0e63de8a45e37ad6f08fb4d6c89dea62308c3569602885bf5b2a5e2ab2a7d5f6253bf94907a1ad26e2af9b7345a58f41415ba4d0d713353876ae66b05b70da4ad156b9cfd37b91bbc00b6f7ed6db06ba4563d75dd41b793b783bb74096653bc97e9e80d07fc622a184800dbc78337c17f2a20825b24ce7f4bb47459ad8d9c4508f559225c1d5a28775492388783b56da96fc11a0bad68530720b3588f423f35}
\pessHexLine{f0afc61bb711226cca62dbc656b77e99da926f357db8c50c62434bda57b76fad17370ce5053eebbd14de85393a4a2e9b62d87f4b2d6885a5264575be3b0d51b27b5aa94d27b8faa683e2a06b80ba26b87d5816e8729fb4d339b203dd6fb8afa0d03683e1f7bab0e581736bdba60efb71841d47e3d6ce24b51ad7fb618d06c1f00b3f536e93a06e4bca30552a10d23f65739a16687acc4e2c37c9f04cc28baedf}
\pessHexLine{b4d9ab674fb5e633fc3a0c67a59ce478ee8608e4eb7254da2f4708d7dfffd819acaf4b85ccd23e92da82a07cd87a76fdc3cf956aeb09950e70d27e689d00a52a4dca6938f46eaec7f2cd750a7efae3b72d1b90468735596adbd8bc515cae681e3663dbe871fbe47033332e392ad828f9ff23662d31731bebf6a97703a94a0037970436bb9d15a299a7faab4caa64515e58367790d67e76dcdabd25fa044fddf1}
\pessHexLine{35d1eaeb9a37eb9ea81a0f3ef637b1f674358cad27dece768323efca05379a78d79eda76e4edaf77eeda9d37197afbb1ea1d4cbd9ba8b8c9d8bb35e5ee9d8077c7de554972630427416c9fad1b567b347acb96bf11d86058edae12928a9b62a9dd39ccb0dc54d9ed63cc2f79d76e5ee8fa36aca64a5ca3fbdcb03cd87672afa6a90fae32e81c0be7f76e54b99cf78eb63fdc281091ddeecd46dafacead1d5b77}
\pessHexLine{deba0d06d0dfd0bb0d807dcbe66d98d25fdbbdf92e0371b480d9a2f3f1bc1b2aada6ad95c27756e58a75749605b414bb15dae238602276ff0dfe48e64f504b03041400000008000000210062f5be1a28050000d414000043000000757073747265616d2f5175616e74756d416c672f5072696d6974697665732f4d41552f4164646974696f6e2f4852532f5265637572736976652f537465702e6c65616eed58}
\pessHexLine{cd6e1b3710beef534cd18b845ab4a3023e087001d5719b044efc1be460a406b54b492c76c935c995ac14bdf601fa02b9b64fd07b1fc54fd2e1cfaee8952dc73fcdc93660fd909cf966e6fb66b8deec25bbb25c283e991ae8a45de86ff5b7e1a8cad83ea32581619e835bd4a098666ac632921cb39c51cd32a844c6140c4b9a4e19f4c916e43c654233a01a32a653c547b88b0b30b83ee63983fdd7bb7bef4ef6}
\pessHexLine{4832accc542a3d687cc129a345d2db4c92426655ce928417a55406284238aaa8305531cc27e450f1821b3e639abc1dbe27c32cc34f529057c727e447c5b309c32d72a2d0d8fd0d1cb3b4521ad7c8614e535630611e60e58de4e231e79728868a9b69c10c4f9364b3f74df22d1c08cc6e6a2a8a75a9b7011e021a2c8036ac4c9253ccf8c8a5c3ae6857815cce21a54a2db02446baafa6585b984b9511389dcb55}
\pessHexLine{cbe994e75952fa843a2bc2da6bcc5191791ba914da607430a53906b581362acdc5c4edd4b4609071651630e286387066512237ca3a4dda996217e8be37e79999c2af9845b46268e08f441e7281e86c081c7937c7dcc8ca245400cfd00447f3194b73aaa84b845488aa28f1c388e77671ae6859e2c133ccd78bed0d28297e22865d0efadff77bfdedad8fc41150205c8da46671c1da55c26d5258fb95a12364b6}
\pessHexLine{66a95d4a921955dc7df31b1333aea4b0e1c1000e144d73f656662c27ac28cd82bc1686a9d286684ffe6e4bdc83bd4b4cbec1709785aeeb88091a49cc4cab3c0a6b226fce11018c2763e3e591136447d007747ca207f08e9a2eaabf2ee1007ec29c77faf00bb81ddd6e02f8d3c182d74707f05e7043d56297abb4e2061bc5443ab2fe4c0d23858d127c98ee2c9e3eaab0f6fb7481252329c5e4f114817630ce97}
\pessHexLine{96197b98cccc12c6baf9e08005e7c4bf12234339021ccbbbaf81c7fab903100c9cd5ff0d4370d8f60b831db4648552e7c1edf0e9e9749aa2fbbe786d0faeeb1255f101b51fcc371aee92175da2d9458dd289745fce772ddb56eab39a205812a5bb6ae815eefe624b518d91854120280bcffca6e969c02e9b2f80b9b571956313b181354d918e516a4e224153be0f7a653995e4ac28284c953e8ea572ae18cdf9}
\pessHexLine{27a69fc5f264620980ecf86823c1d157a7fbee50239a41d46a6bc8b58183ca608fbe8bef352a37ccee056b25e298b48f05d6efdedc5bd621f2466a6f37767ecfe586c3512263c10513f1186b836f90622b8291a5cb94e25c9a8691855fc68af27d28d2d4b509b9137bf2cebfa455353e733636c1e361dcb1eee1efee8e147aeb3a40d7d289ef1b80fe961d216c5ae15786d8bf4651c7f906a49d267831f328df}
\pessHexLine{2c47cbbdab768ebf9d4e60829d02be425dffd6e5c26ec72b1936eee09620c689b24cc51585b75425e1eaf35f5c20d736fc0df2eaf3dfcd29849611766995f5ef3fa1f907d4e70defcf9b21d062bdb3ea8faa71ee878bbd997a3b6c66c3cb198257c0fd055ae3c895e3788cb4af66f57409f7b27593c539d895da3c8f96a7be873da6e991655d76567ae8432e524b7bdf057b10f98e97631cd1f77567557338bb}
\pessHexLine{29b00d4c4d5baa5a562a45ad3a118e2b812f3b3f008e39f2e2239ad2785dc2670694d0596baea03897ccdc08055e6da8b1fd28912d57adf371bb8b0dc4045a01ebef7c339a5748a00c1ff04aff0484e9d6cb874b3355cc3e835d54f641b05620a43e2abd4e87dee2b3069ff67a47b5e61381588e43a9c99e6ba81d72119e5d6e47d585ab3ffef48578123d07ee38002f5db503baa712f8ad0e6e51fcedfb5b2d}
\pessHexLine{e0d68d8fed09de0cde04d677831b109ca3c8eedd171a770fe80811d48489ccfd59fb8f99ff00504b030414000000080000002100ffd3558ee9060000b71600003a000000757073747265616d2f5175616e74756d416c672f5072696d6974697665732f4d41552f4164646974696f6e2f4852532f53706c69742e6c65616ebd585f6fdb36107fd7a7b861182aadb1dc7a401fd2a44016645887b66bd3147d2832}
\pessHexLine{8396689b2d456aa414c719f6b497f513ec0b0cd807d937e927d9f128c9b224a74dd62d0f8e7dbc3bdeeffef1c8f12838d6f9da88c5b280308960726ff2005e94297fc2591ec39194408b160cb7dc5cf0340e4eb9e4ccf2144a95720347394b961c26f13d9022e1ca726016526e132366c8251414b83e1792c393c7c727cf5e9ec4c151592cb5b1fbcd5e70c659168cc64190e9b4943c0844966b530043135e94}
\pessHexLine{4c1565762417f1ab42c8f83ba19eeb55cdf194154b2966f1194b0a91c4a7422dea25d4ace213c99ac51f33be6041301e7d117c0927974884953629d85c0adc4ba5b01286432e59c233ae0a986b03df9fbe44f84969acd02a08ce108dd42b2fb844ac091712371d2d999ca37c5a2c499343bd44e779c6b9d4dab45862d22394b3eba2cd983005b6cc73b9260d0933667dc72267c18d621266da18bdc2fdf6ea5d}
\pessHexLine{82c69aaeac5685d1525214124388b841655e07929d54f00601de7fb00739cbb9890b7eb93ff966329a3cb8771ec31985ceed4b8e1196146bc5815f5606a5c2146b9889c243b2ba3409c7df8b1157a9408b700fcc13147520c768ec98441e922abb64060d9919912e78c3ea208d899d589d1d28ef530372a32fb8ad101a4ccc5ce3466a812635016d4299b1dcc694588a65c88a816de7d3d3a357f1519a8a0243}
\pessHexLine{1ba31f5c6e8ce0350551cf690fe7dd2afc1828a73d06d497f2b95bf2aca10ffb3e3c6345e4ffc1fe614dbe0bf72318c3644039c57d8776b776ad7a4f6d143bef172bdd516731aea620803e7658d03ea0ce4fe432b9a63d25cf32064b635fba6a9892f6a92db3def60dec1adec6524fa94d431b67eb00b053ccb54c37720d3faee9ba2447f0adc6b57ea223a09f4be1d31793c869726549f15f6acb952fdf210c}
\pessHexLine{09c3800b4ccf0e04dc17ba304630810fefffec81f9f0fb5f7d1af275c4918db4f6f40ee9c48cb8957336a14db0315ab085112e7ed86fb1beb12b935784cacba2ee44332c16a2cedc72821f76c853b502db7155e8be79c7107d87f30eae71d6c1edb2c1b767df9931293415a2abeba657da3dd48c070982cd59ea5a40533b24f6da65f850e4f1008170023fd5903ebcff6d43db4616c1df7f6cd63ad050df212a}
\pessHexLine{0cb1431e6bb5307886ba7f476681b452c1059325afeaf5f011380d448aaa4c09676b3c41303ee89a81ba5b554ea9ffc839a8ae2eb27e56756c8fa2b8304c59d21186d838d3132ca50b0833dab28b26548edc5512db7596794510927cec341deb2c83294ca3c8c7eb14d3c7f26c267dba596cb70321f3a16c37a29137de1d7402cf9f3a826fb550fd007a245ed3feed6216b505b7c2b8491a4f26e0deeca05b2f}
\pessHexLine{b8e3d487b7532fd4567b3bd49917f63621fd517c3f466dae71ba13c07dfd0afac05c74cc5cf68c71103fab3593ae35e3ebac71d1ff01c3e57a7569aba3198bb744411419911174789758b24ae3a44505ebce7da9937760c515df6e4a4edd10a2cf137fafa5c930bf01298d5ac06d1594bb43d8bfae58bca77a7121fb7defba51443a36ed0a5065e175793b656e0ef49f7eceeb668ddbeb3ff36ec7a61ddeae3d}
\pessHexLine{bd0b88c7b0815317a3cbb8e738382acc348b9361b2646a81899757d714ca403f0eb606513c019117af035c6e67dbf3ba314eb185e9047e613083c43be557ef94cbb64318c20cd76dcacc51aeda94a471c58d4f07089114638154e6903551d49c04bd46ce30476775fbc66b5c9be1720fd6d11e5ca1398795869e782d3a433d4e1c655a3c6b2f5d1fdf3e108833c62b00fef6be87ab56ad24581ee1ba459821e1}
\pessHexLine{d2fdae8d08bbec6bbfea0961654825841266056f726cb9e89473f7d35df2280b9ee2dd315faeadc081a873c1a86e137e7268dd263cbd332ab8bb42550b746fe8ccdab8a798fb9583deb98bc9a6fa43b16346312e71ecdac8b6248832ea6923011226808fd50537486940d6d79a877437ceb5a5d9de028e4156a45b1320dd848cbbc15df274fb64bd09de0e3432be3f7b7c2ade8eb616dcedfee44c9c4a3e2fa6}
\pessHexLine{a272c190bd9baee9a855afd984742341bd8624ab3ca6c16be9e6aceba7af6a5cdde8ac770baa2e3715730b070f1fd5c3eb000c7a44f9388eaedd6107d8ff8b839a6c9d758653df74473cf6503cbfb9c9ca82b9d4f353389eeb9096a82761857f597847760edd36c82742bde5fef1a37bbffcae54095dc81f6f583aaed9b423e1de38a8452e1b67dca13ed834db6d2f46c468459633d00a5bd99b9d19778ee38c}
\pessHexLine{43bcbcd339da6f01a06bc40decef61bf16c056aeb511d46f044d27f1f3892dd8da5208c5d00b811bdf05debbdd9bcfe6a967474c653194dc7487dcea07f422329cf35dbe7f9de71f2dd326a0b7b07ea0403f87f19f529aa4a270c1551c638d0376fd2a66b51c7c9fdb1134cfd0cde17e5c865e763e1597cbd62a591bc5e7bbd0e1b876ed1bdd3f504b03041400000008000000210091251b619e050000f71100}
\pessHexLine{0043000000757073747265616d2f5175616e74756d416c672f5072696d6974697665732f4d41552f4164646974696f6e2f4852532f576f726441726974686d657469632e6c65616ebd57cd6edc3610beeb29a6280a68935d39d9b6393871818de122019ca0f9430fc156a025ca4b80fa0949d95e147d803e452e3db4af9527e90c4951dcedda6bd7680f71562267e6e337df0c4707b3e4b8edd64a9caf0ca4c5}
\pessHexLine{04e68fe64fe04d5ff253ceba0c1652825dd4a0b8e6ea829759f2964bce342fa16f4aae60d1b162c5619e3d02290ade680e4c43c975a1c419ee120d185caf84e470faf2f8e4f5bb932c59f466d52a7d1862c17bceea64769024755bf6922789a8bb56196008e14dcf1ad3d70b799efda4442d8cb8e03a7bb5f8902dca129fda267bf1f65d76cc945a67cf9528cff935e61f8c90d9b1645a8b82c96ca18459d5dc}
\pessHexLine{8862d8ff8a99951467d97b56e0dbecad68ceaf593a150d23f32439987d957c0d2757f81e58f0086d650f8ec890bca2571a5143d136da201c6025929724163372645abb798564c38ac90a84b65b4a38e355abb85d35972d6e2d79c7f10ffa086e93d8ad2544c3470cfcf8c9143ad67195197e7538ff763e9b7ff7fd3283f72bcc26a6a41186cf2e5b8559228768c975229a42625680d79d591318241b5883f9d6}
\pessHexLine{0e06938ab3720d175c894a20c44a5cf17276294ab3220007051d2a4174844af50501224b3c476d83af512228a798ae29342d3e432154d10b0348bae435826236bf561a0dabb946b9f138a5db32a07ccc6078435940a76ddda1fe6646d4510a1c28e036713119845f206980414b5ed1997ea6f7bfba231ec26b667ec37a191c59a343f811a59ecee117b0db26937fbe82c3a304e0cbe73f5332c92e988487010f}
\pessHexLine{3d4ee01b08dba71427c37ac8a5811c527a4209e45d7b89ffb4f7f9e5f35ffec8d021e5bc44c9da1390ac0a6539a41806cbb137984a81d5fcbc6db1881bc0903d075b729100ad637b7a4c41cd60a5f4c25190b3ca709507c7b9739046c44cf084700b725287f1d06241669cd94075304f45e54f83f09af1487697f5cd25ea927e4d2696d123eb097d5dc3313dda4e615a821b338ef981b335da17d8e0b48ffbec}
\pessHexLine{e90fd6a34649c2470f70ba89c4a50ad772e4727c4095b7c5f88832ac9749d22971c10c074fae2db0dcdb422adb4b9785984dd174bd39c595e120f43b22158d8852bbed05190ffb5e384f6123799e04b6835fcf8b77050f207872aa7ce8398d12bbcb2a8e6a0d89dd745c0f08c6246d21d8f23e6487cc470ca3c334dd001a39185f05338c56f2023bdd08e9cbef7fc01e04934d9d38f8834e24375e25f8e61ede}
\pessHexLine{bd2b141413f6562577b7a6c65bf75de72cf773e240a3dd8ae1a5b492564d6374bfee3346ab477b0ee23a1b40b85bb135b7b6b96beaceee6a66fe47ced1228fee079f226c8c4394691c805adc0015416e407d1620e2c16fee975424c18f27cb9336e6d63b7415b8cfa315437079d6e244b4c56324d5ed489308fb838da0565a83d7ba9701482f73c973f75f65c6d277c8745f14b4de5604d79dd0f58f460ec3ca}
\pessHexLine{e055f744e39debff6ed58faad9cd4550aa3f29eaa5f01172b885f2e39a8e18dea77b5fb738d2e2541785bb41f8f78f75091fa9be9651c0dcaf95ee4ab16c2c9f0eb08a156bceb9dd785b25a1958d83595d86147fea71a08a244c374c292e3cf9696c1cf84f6fc8d7de5e4e17ca6d116ff2bad36d303b88cdaec1306a092815e70a1e0f4fa3b6e046391e4580e0b6d4fb55fb7337e01899754c89a2dc2cc3cb58}
\pessHexLine{13419b1b2fd1260c1858fd944ecd6565dbc03826f24f43eddb56b47473a16db9b34a286d1cce712cac5a89e7a28f8c3568de31456389fdfc18bf23f043a4eaa51cc77b3769ef9c0efdc7c2ff39c30c0363daa9b63cf9d4a3c0d3d870e32221ffd1be106a1a6eb7c928e7b07194f7f6744ab6b18c7156fd1733c086ee764cb9232376d40d8f93296c03224ac35182f458d7c935f197f12b337698f43f6effc384}
\pessHexLine{92fa42b1edf468f79cbf017cdb757203fdf726fd2e845b6443b3ddf351845fde382520e469b8bb69fe8f243cca9e5a81fb0cddfa1a0885b4b37876974a92701c436efa42fe1b504b03041400000008000000210003867eb99c070000201e00003a000000757073747265616d2f5175616e74756d416c672f5072696d6974697665732f4d41552f4164646974696f6e2f54544b2f43617272792e6c65616ee559}
\pessHexLine{cd6e23c711becf53549083870839aba512c75622035c61132ca26c6c4901022c64a2355324db1cf670bb7bb412820039da4f611f02240172cfdd8fa2274975f7f4fc7166482a4e7208e035484e7557d5577fdf945e4c828b6cfb28f972a5218c47303d997e0c5fe4095e22db46304b53b00f15485428ef3189822b4c91294c2017094a986d59bc4298462790f2188542600a1254b1e47724c505687abee029c2}
\pessHexLine{e59b8bd76faf5f47c12cd7ab4caab35217dc20db04931741b0c9923cc520e09b6d26353032e18b9c099d6f66e932fa5cf20dd7fc1e55f4dbd9efa35992d0b74c443737bf89ae902559ae83e0c5e447c18fe1229312632d5029c816d60892829849f908ea03e236085e93ed64612cc9232e9670932d1659cac9db6dca6254c004b0e42bfa2834c96d730d7ff8dd15dc3d9a07f6fbc4dd47bf46c10da948b30fa0}
\pessHexLine{346e215774dc28cd08412e586a1f655b944c2470c7b5b93c0191398b2684d3072e31820bfaca51054ca23d8f0f5c69639c603a972c9d887c7347c0b3c277ef11becf51c418bc232f4f3e1dc37b1e4fd26c49ff79c9c97b0364a4f1e16cfaf17432fde4743cfdf493c9e9c9747c7afaf3c9e94f7f761bd91808b6414571c53af46dbc492c1371b62110d81d055711d8f42808c84701afe95182c92baea35f338d}
\pessHexLine{d75b8cdd83b74c47af080ff938935caf36a8791c045bc9ef498cf266e1fcb9ce7249faff28e0cc1cf913849c3efd8a500a054ce0e568547c2581f300e0e9dbbff1e89ea563139c6c834bf6f4eddf3beebd617289faf87be127f0b2e7ee14371b56b77a2e70ae0fd043d743c35b0e4fdf7cd7b0930e9d935692e442cb0c56f469c5ee1156c6267a16676229677269aeb6761a8978c5c492aeb33f9c43e900306d}
\pessHexLine{0f928875a30b77531826620798de116308d1fc68d375e4108c745154a16d25244dd8860db7e9c630c545cf33ab6be7b907c83f7f8b917adc6c20d47a7d49b25746d93ce1eaab8ca0a36373983f47b61031ff5a120d436b313726ed02fb46dc33c9a99a0c8a165872baec0d6770854baa73948a80739ad7a5986a3da7af9fcb6cebf00d9fbefe33f80889711d293e8a8c410aceed8d7c51a4c2d3377f81b5692e}
\pessHexLine{c2fe0e9521d14b23402d42d92b9cf8975f9ade43b57f613b4d53b6fa3ab55fed11e701a6340c48e9d42a74771da3b4e779e8046c26567a862e1bc1d3d77fed82aa96917d589dc38935bae56753416546382436e094b373d4d955cad4f119d69541aa37871a951bae8c602b232be7606ded54bec4fbca6e3d72708561ab6bac47911d7f74c3f99e38876bdf9746044c210c47a45aed8251d9275d7754ae7b9cf5}
\pessHexLine{f615ef80da6be6ba88dc330c5cbbe4f3a6012862350c32913ec2bb9a35633b15539c4b5cd004e39a7a89ccf1964884e9a42b15bd6c5b5f7a2a52e3e6f7ff80120c57de513120fcc82a0f143974b637b61534650d573a6a757c68846108e05171d9502dd7af1bc0d4b9e160c4f773c76e0d4e0e6662437395dfcd63466c29bd2df4ee205d825102e72e3aeb9f639dc0ad0fea22ebb28bece923eb3d7da44c397b}
\pessHexLine{19f933edc89cbb47f2def0d395e90fa585f4e4fb7f16ce1ab26ad3aa1df8664a01c80ff0ae89341dbdb54cc3655a5bca641d297622f68833b556b71f1d55b83088452d539ab9b25a8feba53c86575996460f999c2f1845a02a3eabd77135c7abf636c51a312ac8cf35f544df6706d267c86b7fbc5fb96dba302f01ef36634ed2c52019fb188d8b488ccb08dc96b5d50dd76d415e4d16f5c07f02bffcc5676d91}
\pessHexLine{6987885ca4f5d45b9125940047249e4b29736e28f18af4ecc93c733f713deb9c9964f3da25ffc9a079892338e9d1d2c773589b4d870cc6d170a72a4d3876681ece1d46be33fba15f0fffce7030a11db75e75c6d098c58d21524f79df11f69034cb7ffe7b14ad5fb03e2f87889aef90f42ea98877c43a93ae1edd3b27b76aaa99610834a746d348642b434768b22a5d1cf1a565194a2befabf7907a81d76850d1}
\pessHexLine{c73aea3c453fb4f181c5ba8723d77050f4b2b352dec2dd26ce3d97ed78a1f59db3e23aff5e2738a4171c5bdfcf907f5647a851fb4674e8b26271767579e982b4e37fdb57a821daa7b04de1f8d811347edb482f6ea77cf96afb5d7b66948aaa154a3d7d289f43b33cc107faec21aab2dd262f6fa66b21549125cb5878774e3786564f42979efa1f3ebaedd64184ec196a3c31c336a285a256a9fb0ad97d3b3ea4}
\pessHexLine{44fe0f47e56e61ec968543fc80bae8d7e372a2c85ac3ecb9d9754fe05ab3a5d9154b4450d4bc296dd12cb6e90d27133c364b19b3a835b3cbed8a69dad8fd7392a0db45bbddb533d1afa8256ac685db612ba3619209b4ebef2dd334c144049317819b809e38d9f172c4ec5bd97c3f8383575830b04ffa01374a87ec940a0ffc5be1e1aba5672d977e98f592dfeaecc53b34097d49d12ab2d1d4badd3c1eb0d7e1}
\pessHexLine{cf5f987833ddbaeea085dd2196fe0ff16e6ea5a894f520b73b3185520ead2621dbe9d33ba4acf622efe998e5bfefcce8ec62b2b6fc787bd470bf52aa46cd49e788a9b3ebd6a84eb14b09a928da977ffd6abc7ccd544c0d890e9920be11496effa2046dea6afacb3985b828c15e3429070acc9de02217c404e9076d6201e79f7532f73a71b4a2863c8eaabfaa0cf06dc7e00753d2bc7aeea3da35d65c45c0debd}
\pessHexLine{13858e089424d9e36f185350c73e9a0601e16cff37f817be7f01504b030414000000080000002100ac19a666bf050000cc12000040000000757073747265616d2f5175616e74756d416c672f5072696d6974697665732f4d41552f4164646974696f6e2f54544b2f436f72726563746e6573732e6c65616ecd57db6e1b37107ddfaf98a22820a112e3c848911af083ec3a455025717c410b18ce82de1d4944b8}
\pessHexLine{e49ae4ead2a2401ff327fd84bef753f2251d722f5a49bec1709b0681ed2539d73373c879d68f0e75be34623275d049ba30d8197c07ef8b1447c873064329216c5a3068d1cc3065d1094ae4165328548a0686394fa60803b6035224a82c02b790a24d8cb8a2534281a3fdb19008a3d787476f4f8f58342cdc541bbbd7d88233e459d47f1645994e0b895124b25c1b079c5c785f70e58a6c2827ecd8884c383143}
\pessHexLine{cbde0ccfd9304de94b2b7676f613fb451b76eaf804ed23850fa75ca847c81e7263968f903b5789cef2c2e12db2e74e48f6963bf64a2c30fd59a46e1a45cffa5f455fc3d182270ea49ef7e7daa490686330710aad053d0e092703c05342288acee8d38a059048c1254cb8a3ef39626e810c4bcc50b574f1ca45186b033843b384b03ef7f6595096f880e14a530570fa83ab94f055c24e859a00e9cba802b8b41a}
\pessHexLine{6c9187c0bc43b8c8a94084034d3ac7642e12cad15f3c41d24df55038480b7f863bafc7cbe81c8dd79e1badc7d105c5b4f37d0fae45d2977a42ff6b5ffbd73e6bcce1626ff0f2457ff7f9cbdeeeee4e7ff7c5e09285aa523c439b7b53adfc6e0242c7740509bfa272b59452da8aa2193722acfc866a268c5621637bf0cef044e21b9da26498e56ec95efb9072838e7bc9dfa388225070445a534c0f84633f52f2}
\pessHexLine{4f734cca0d0fee815094c4a1a11464e844e221eec359e819637dee0cae3251e1669d3618529470729a7226032a026ddd711e7c9532a0f00324e0dcc750a907356e1d4531900b5de8686a73f243d2c2094e84a5282ca82eec4540ff3a9f3ffd0182f65e916ed5838ec4b1a3684081e8b209ba708ace915c3e226922136fc907ebd554db6b073c43907f8434b55e7db07d80b2d8dea93dec76bbb05fdbab17d973}
\pessHexLine{36a39f7434b825fc177cf8d0d855dc11d0217a5897597d0ec2671025139f3ffd7973e8810fff07b18b7115e63eec78bcd54624ebc9a88450123d77ee3a485983bbb24a1eecedc3d59214f23c97cba6aa4e7d61c2ca8be8c962264d7fff4555ed8c0611d49a395c74c8f00f6d9d64fb21dad8731097418b25f203ad28860bd2751c04625fd9376d8fca8a8f09f01ed111ce842e2c2d5c3eb1770310bd0aac9553}
\pessHexLine{a1e66ef2eaa42ac6d2ad75372fdb44e25bbb24928a40e83e6f28a4640aa888362d927299289a083c23e2a68b432ed799e455e0fbb2a36ee211bbc12465394c7d7a69e73e3e21f17fbfc72b97cad7cfb64f5b8dde72ea0b365f59054d2505685bb5b4cd46fc9ebe5b3566f31e698ed916e15039bc2b1c6dc3eab2a89860ca6708d3c27f5369346a3629811258164099f346905782c3f57e69c41eec6c89687029}
\pessHexLine{a0d46acab273f8031a1a0aeb9f1fd3c23345b771523ea06cb7937f0b3c4f09d00aa13b3ba5c60ab6b8aaece6e066a0bf1e45ec63df26943a17e621edf28593b1c11bf0ed468b761f959f10654890276a5f24e5ef1b13d610796928269e8df13a5e68b35b92796056e81c682d19adc614500631c4e41b3df66c6b875bab13bfe537ed32cb9afbf798189be1c295f750b9b63e3330ff7cf786f538ae5dc16be884}
\pessHexLine{07bd8fbb42a21df75dcdd21041d32a32483da1f9b2cc6814a402ebdc8b247c0303f8407a3620dd5f15d8a38ba12c011f51ed3b7915bbb98e733dbf6c510b5c0826eca8754df3dbeee92681bd1063934643d13777b61474737ace148bbef5536d39b749df05cdd4666f19dbfc2019f26bd76fed919e9f08c20863df510f1f0056fd276b0d5b8f17ba0befbd222aa25f1f43d6de8cedc4addbea355ec45466c401}
\pessHexLine{55dea2eaadd47e916c3c43ffbbd7f9947860ca062b183d4709892928ed71fa580ea189304941d566904bf12ba9f1ef2da152f471ad4de3f400bb0dc25a386ea05fe159c276ae84a30c1f96d6d8496dad837e20f535e7036bd24c5432313cf38bed397785ea9eefa8da6c4022d16a624e432dbd2fae841bf125cdf16c3594c65d2847e3f26ede2e9fce7659aedb8f22ca49f871e7ecfe0f504b03041400000008}
\pessHexLine{000000210070acdd9e11070000e41800003a000000757073747265616d2f5175616e74756d416c672f5072696d6974697665732f4d41552f4164646974696f6e2f54544b2f47617465732e6c65616ec558db6edb46107de7574cd1878a88c9d82e5aa42e5cc075dd22a81b278e8316080c65458ea44dc85d7677695bbdbcf603fa03796d7f2b5fd2995d92222dd99573690127b6f63a73e6cccc59dd4fa2435d}
\pessHexLine{2d8c9ccd1d8cb21876b7773f8727758ec728aa140e8a02fca4058316cd05e669748a050a8b39d42a47030795c8e608bbe936143243651184851c6d66e4845649058ee6a7b240387e7878f4e8e9511a1dd46eae8dddebee8233146594dc8fa252e775815124cb4a1b07824c78520be5eaf2a098a58f8d2ca5931768d31f0e9ea507794e9fb44acfcebe4f8fc542d72e8aee271f451f038d809557897562863013}
\pessHexLine{0ec93eeb6c149d913934037ec6c2541785bef4465a5d9b0c3fb1647466c849a966a00d39d37d9a489748f2fb8ac6c97b9b4627aa5880c85c2d0a387c74720642e570a6a774acf4d75a100621d3654510e4291c0a63248dea2cabab05e80a0d6fa193ed97115b41d62497743c2874f4fb156872d936675dceb56543094d27cc0c1d48eb6dd71768a6ec086150d52ef56e7683ed511446a7e93fdac2e7d020385d}
\pessHexLine{2574796b2b999235162a0d78e58c8878aba538233c2758b7bfd8829f6596147a463fa20941f23347297578b5b7fbe0b3e4d39d07e7a90fa8122586cdbd385e0f1e2dd38a31aa9d98906f16339e8aa20b61a41ff915d585345a95a81cecc1891159813fe81c8b14cbca2dd287caa1a90c3ac13b7f8f224256c1119d9a63feb574e977e4e0d30a336648024f3d2fb4c23db8a2182321b5208f55c2709153186242}
\pessHexLine{54701a18ff066e1a4b81fcca710a74db4fda7ce7811b29b2ea917031fd3a26a2c168cdd530421e6426a99856ee47e017a77afaad8269ad40d2f66f2967e8b8047662d8ff8a96001474f3cb668a2eda8737afff92e90571ee1eec6cc1847854e24cbc79fdb75f9e664a9305054e1d5d4f3b5ec630f299bcfce8dcab639a3fe5d1712eed4b4daef21ccd06884e023513cd14af0465a39e86ac61e26c716a739e13}
\pessHexLine{524d6a84a4e8e0594ebe3b4aa35b60da1dc024368789974f6e58bebb01aa22ee7f9ac47e1574d0f2bf3eb2822e1b4d16cd2a606a190df3eef35c5c20ccf97a3225d36a660ecc8c8df3262dd76573a128069d63b0dffdbd0bc2f923bac5de83388e53c314b7f8efa19d1bc42de2b6ae04d5048e425b10eaea5298dc7601e6f1c57f45ffb571bd5b4cd7658a6b4a753f3d8671bd29ca8f30b58bb2bc3993046ddd}
\pessHexLine{7cf5a4bffabf64d07e8f4937b0a75f32a7d424f74263c81c20757fb075e98be804a7d45c5818688e3157cda6bd2518d8102893465f173a7b153a63c3cb9c65c3c40f33f9bcdce043b8a726e1e0a46dab525999a3bf7b4db179d634125c61a677eb6e6567f43ff3f3f94ad1990c4bf924be8d5293782bc4f2ed797e47a2df91e91b537d85eb1b937d73b6b7743ff7235dc98cd369219c4335480312a17d39851d}
\pessHexLine{d57d4de574a07b29c8f423ba26396c90e23df6c735cd565d2bfac17096be645db0b971206f158f573b410badd13b53a944f1a1148f6a936985f172c878790be3a93634c58af57fa7a43bf90f97d2cd59d876caf852520da260751ab7f396664f655515f88eeef655a2827bf7d6e9223fde6ba7fcd983716359f33bc4fa8386716a687b185e20307862784cb4a2724ec59c68cb93fc28685f25bcc8ae22f2d8e8}
\pessHexLine{9911e54a6d7da624d16671284d5653ac48e96b4380976c485ab25887a0d6db3ef7a4267e85875b9a0992df32a3dcec83985ecadccd63aa5fcdf3a105d55b1002b1fe9471dc5c465c1a8652351cf986624f3d2cbccdfcb381124214f29726a30b494f0a3a69c8232aa3f48cf3af4824e94443fc40ca9382f2a660c3484a9535d9453d4a39396554a57f67e6817e2fe8bc13ff4a7be1a12db02c0530a55b33c7ad}
\pessHexLine{1963bfeb7698d3d3d6e63e6e3da7db68d160ef11d586c03aac028c2b2835046e8dd90cecf1e092908bcc2a5d85f731a57af786688a4c401bafaa4266fc8ab8f6946de9d78e3f36dec24146aecdc576c3510b0beda0badffac5ad98cdea5a3acf352d596df1c969e1c6b6ceb2b1c5620a2a34e5a63e71284f9a0bb8307505ab3d888ea69b3a237a53a1f97111fb7178c83878bcac68e37888e05201f5d5ba6730}
\pessHexLine{7983d781f4a7359aeb3a8a876db5f9df70ec24c90a945db51f601950fb20b82f0187f1868abd775db8f22e51bd5bf0a9957539d1b5b2140eb89d5171e46f317a3945b5c667e216d8f0cd85a5204a923999b0249848667b85c24cf1cce848c5053f7c5747edc38b7a4ed815e284eab0d7a3cd9b3ffebcad25aed04779ac7e836d6af9f0fcdcffbde3ff5e25e7f63977b4d1b0a5edc469292ae8538127fc41ca3f}
\pessHexLine{831b2d41f1b8f6250d4dc6eb77b72d179666f42a0dc7fa7cb964b4fecb8d4d4e1f0d9fcd77326890b4379bb4fa04dac830f1d62ead28c39b77adaa918edb2b6a64a944c23793fe45198a5a5f972ec3f56165c91a22bf177932ccacbbaa93616908eaa4af2a5af0df5654acf17a39b8a9b6b8eee2fb9016c455ffdfad5f2cff03504b030414000000080000002100df7bc33624070000a51900003b0000007570}
\pessHexLine{73747265616d2f5175616e74756d416c672f5072696d6974697665732f4d41552f4164646974696f6e2f54544b2f4c61796f75742e6c65616ecd585b6fdc44147ef7af380851bc34eb262b81684a2b4214504568d536a80f51ba99b567d713bc33ae67369b087845e295171ecb030ff03bf827f9259c33be8dbdb3d9a55525a45c6ccf9973f9ce75e6de303854f9752166a981301ec06877f4193c5b24fc98b3}
\pessHexLine{3c82832c03bba8a1e09a17973c8982e73ce34cf3041632e1051ce42c4e398ca25dc844cca5e6c034245cc7859820959060707d2a320ec78f0f8f9ebc388a8283854955a1f71b5970c2d93c18de0b82b94a16190f0231cf556180a10acf164c9ac5fc209b45870a3f4b2e8d8e8e64ac1254e82b61be61866b7c90acb83e66139ed93521676fc185febec8791c04f7861f041fc2d1158b0da89c174c2690b16bb5}
\pessHexLine{4038a6aab0669d9c7c0b2c411c82e0045f33b51c2e5541561b5e4c59cc2156d230213598a58273793e9c88869d8e8076a94ba4c5adedae00796a401501a5e50b03b8690796c2a4c00a7c2ed050a41646b00c2e59b6e0111ca11f40ab4581425936530552cf9128e15781d0e81c63323ee432114c3e008146e4e9b5163172588a8203d2205fa933042001a3ac7d999890ac8f356a30ab360768d2258227948453}
\pessHexLine{0460f7fe0ebc16f1305333fc41cd052d0d5f13de91e157fba3cf3f1d8eeeef9e45d6c192cdb9ce091ac723df1d7c1f1d543b23e489640a3d3347dbd9042347f3989682009193e0f334ba6b583a2bbbee602d2432b957e148ce41d4510f369914fc129ef399d088ba8650c23e3c616600fb0fe16b0cdb7004af400ee09fdfddd75210b98d84587e4091c124f0ab1c5380dc5b3bb4f59e2bf369b5bc4676fb5992}
\pessHexLine{ecaf94ca4aa1870c41b10ee3362879653ba8a9751629d44616ca4bf8b4257264f80084d0914b7a040079a11208a7423e4ec8dfe69a567aef1b541332ce16f68934acf0885981f15ba3425ad6881d6daded2a885dad1b0df0f3c442f8e5a9c6727006199fcf1918f343cd6cbc140966962bd2dd1e95cb0f61049fa04bd043936b1413a74cce387eb88bbfd5227e56733e631e614f7b16ae0ac5cd00e10a122b0a}
\pessHexLine{dc853dbf12b4e010b5ca908730bb307d09743817e73b58971692127d5aa87999ea58d50d683193628a9e94a6e3a08c4f0dd64847df50e0132506e10e551db5242ef48d478e6b061bc2c982e07ca33d987c2fb144a109d886745496b2235b8c5edad235a8d39215336ededa48dbebdec9cae70d87f76566135015a06332d8af6fa80dd6727cefe64829bb76a844b611f128891f96ffa3bd08db0a566f6d8904bd}
\pessHexLine{f583ce4358b2768d40781f530bda6c9a15f110c6c8a358c2a98fc9b8bfefccc1a386fe6d01699cbf0691d1b6888cfe2f88d41142ed7d4cbcd684b52720684b255ec210ebcab0b518cb930ff6eda47451ee88b94b3b1d59835561649115384e84be50382f75a55d6cb60a6e7efda3a3c645f5bdf625322d14a4f894b24b0e6965350e3db3e2a098117fab725ab9c503f48e17983360c6b26b0b73c730fadd6c57}
\pessHexLine{980a7a13d68e8b4d76b69fdf9799fd8fae952ccf711843859b67e2caaf8c07010bd796be5d83c16a6cbd0f67aff875b3b7b7c081bad7b1981a9a23ebc34639bd56937833539647107b18a0ffb6f494f3156b0e164d4723aa7af220047eac10fd1942e2beb6a3d598bacb9ec984b0ea34f7fed44536b413733b20bb73a02d02fd41b0db85f7b75064a503afea827fa824b741f7b20b8f6d1d5b4354065ddd52fc}
\pessHexLine{f36849d3f702f2ed76181a429af7686fb5f0f5957432631b055c54a5b7b9ad8aec63d364650350c99bc1e4b6380a5346ebaccdc7897d5c0b0e73537705b9b5f95be5189b7872cc9fdbe17421cba36f59586e1bbd1f41ddaa06565a79cab1e9bd1eb132cad702b75502fa63a705a8e7d9b72e6ed5044381e83465cf31a8ad6a25d3cc5879f53ea18f7d558dae3210b10572adabdb8ce2afbe66a0b9bd68ef3fbc}
\pessHexLine{f58b6e669cecec17a8e6e6a69bf937bffce627f2781b39fe04d115187238fe5f01df5424b15458bd90ce8646f9ba421c0fd630b07ebd2dc32ce74a9451d3a9ca04509a198a6fa03a9f4e48c78a5743e3c9255f0adda2d606c5480954616b6a52785bded6bc8919b451434e71daa10d98bcba88d4366e36deb878739362608c2532ef67e4acaca49b626af0dfabbe8d5d623f88ace0bafa5a91cea7686fa7aec8}
\pessHexLine{83f674c134da6b95239e362e3048cbb32ec61fd56dfa5646a5a2accfeae5347602a54af2504c6bb24ed74144b10a961ba369267c3af14c57e79c417534b18cad862902e2e3fbc5834740b72170ea41d61abfd384884341e6bca04548cfac7d9d54a8ccf3e5836326eb2872e70e369fbec54e74be93e51b4421088da40d60b8205436373834b3145dece65cd2f5417bed5c5fbe824666f686c35ea83697386af9}
\pessHexLine{b4cc0f67c8f19f893bb79076b80a1b486edefc153a877f3cb83907df017c04f6a6b4f429ca88e62a19639b1843486f66a9c6b95ae22f49ba79f3f7c06f5493d21d5bb08bc43c3774e7ea5c85f7b2de1d24d71beccf5ddfe70a80965b3f3ae0d52b4850cb8457d7c4d89cff6c2e48ba28ed5538a1d968a9fd73eb4df8bf504b03041400000008000000210026f96853ca040000fc0f0000400000007570737472}
\pessHexLine{65616d2f5175616e74756d416c672f5072696d6974697665732f4d41552f4164646974696f6e2f54544b2f4c6f63616c416374696f6e2e6c65616eed57dd6e233514be9fa738086949a4645aa562055d8a144a852a4ad1d2ac84b4eab6cecc4962ad673c6b3b4dd3d5dec35b70c72370cfa3ec93708eed994c92b65b54901689aa1979ece3f3fb9dcf9e9d7e72a8aba591d399834ed685c1eee0293c9fe77882}
\pessHexLine{a24a61a814f8450b062d9a2bccd3e42754282ce6302f733430ac44364318a4bba06486a545101672b4999163929225385a9f488570727c78747a769426c3b99b6963f71b5b30425124fd9d2429743e579824b2a8b47120c885e77351ba793154d3f450d37489a5b3e95199e99c1cfa46baef84439bf2f3acc2ec8ead2f9c54e9a970b4a11466990e8d74b3029dcc9264a7ff49f2299ce84c28109993bab4a027}
\pessHexLine{def1d1e87bc884314b28d12db4799d24a3382d724e80759a92034869a0601d9a027349aec45d14bf284157684499c358ba148e299f136d16c2e4c9484f265a49b64a264bcab3c8f59cc69763b8d606c4650f2e851f6634641d97255ebbb8f80ca42fce151a8b8d32f22738d5164d81fca6ea5847ce159cc2a64a6c7dcea1e739eda2da2695918574f20a61cab9edc18292457e81008b9530abf80c4ea5a5a8e1}
\pessHexLine{25a564f7cb5ef246667da5a7f44fea24e7b2ff86ab903abcde1f3c1df4075fecf5f6f676fb7b9f0fce535ff35214680947d8aed70fc317e9306a48493789692a7951cd9d1813982cfa4225c99530d2cfbcfd563801fb305a56f80ede22034496539a09253f11635447f52c0bbf4b38d22b8e4661518810d3cfda1ce79420e996d01130860c6e5889d6aa0bfb09d05fa77303af5e81e8f2b3d319c797274f7803}
\pessHexLine{8db36eb70b0710a478631ab2e5b5919203182f4951468d6469f2ab675fc7f1b835ce5ae31b3f3613b5e971acfde1df737cdba507c4211ee9f84ebfcf18044be9570de86ad0ce9953c64b6a8256d3f52ba32b4118a44a13729148890093e3242c73cb4327f097c289038ff77d88dc40d400350aba21fc9951b4ee77a40b6910defffa9bdfeadfba2c506e0bb0da2010b528166ab66dc8ac39d0d012acf078405a}
\pessHexLine{525737eb86f7ec213b413642ca7e6c2704563d5e29ea18eb49cab73b732d35876f77ca23cf7b85611fcdfadc05d438f7fab04ee08513668a2e44f6d1e5b2e3f98a24b85fbb5bb0ae3d69ec502481e218b611cf8da5dad09a500df428c4de78fb6b42b101ea366a043a9d1510efa9643765f00675d4505e077c981e66a29c62cb580b56113e67ac76d3706d062e488959c0cbdbf75d90ce58fc1e394a3f45bff2}
\pessHexLine{9c36e13575e7361bc6e4b75a9998bb05494f450192f1c4eb63301d74f5f8dc0361e8183444c87c1cdabb5019b5fd8fce87a2730b47ff0658c5c783cebb4ebe35900e3768b38a1759eb2f4e74a1834c97ce68658356b5bc0b8fb5dc7f0389a1f22bd03daaf4b085def7bffc1ed71ac43ed2c206f21b90d155dc997946071cbdfdf947acfd3d90d193889a8b72db11ff5e03fa1453bb2c0af6ac1bccfe132678b4}
\pessHexLine{654135161aea8cf005bb40ca4768a6409d416324d0cfac3fd02746171eb2fcd1411f014ef35b22f946cc770a9f7bfe1ae07b545013a940f127c5727545f06bdeddb58f9236e8cfe6c5d13531b4bf60af11b0df17fcbb1df18c53b385d315b423986fa5cd75d27c101d7e80596f69835b6e666956ea58c1101a857007078e83f94d0e6c1968e967b59e015baaef23bf5a7e9df998f5ccf903efdcfe9e4df8f08f}
\pessHexLine{7bbfa6fe02504b0304140000000800000021003d11b47dd5060000481400003d000000757073747265616d2f5175616e74756d416c672f5072696d6974697665732f4d41552f4164646974696f6e2f54544b2f4f766572666c6f772e6c65616ea558dd6e233514be9fa73808018948669bac40102852b7148428ec6eb72b90aa6ee4ceb889c5c49eb59db661d95b24ee7803b8e0029e807b1ea54fc2677bc633}
\pessHexLine{f96bca925651667cfc9de373be737cec07fde450950b2d26534b9dac4bc3bde187f4749ef363ceca940e8a82fca021cd0dd7573c4f93135e7066784e7399734d0725cba69c86e91e1522e3d2706286726e322d2e202524598c5f8a82d3f1578747df3e3b4a9383b99d2a6d4651179d72364bfa0f9264a6f279c19344cc4aa52d3198f074cea49dcf0e8a49fa448b99b0e28a9bf49b83e7e9419ee349c9f4f4f4}
\pessHexLine{ebf45069cd332bb9316f30fbf115d79785ba4e4f38cbd5dc26c983fe5bc9db7474c3324b59834dea92308158359bae859d1293c46f4a78405852151401a67448a7708051739df1f70c5955f62f203561961bba51baf28f6405654ceb055c669503641a729ae14d00223ca61e4c955c339953a915ac1186cc946938db9be2e0a0bd7fad744e99d0d91cd3e83b91dba9a11fb976d83929c9934b553833314168c2}
\pessHexLine{32e73081cf4a0b85b0ea5af59d8d08ab010104a25d727c495b2c92337860efe31ebd1459bf5013fcd7eee8bf74fe4e2dbf190d3ffaa0ff70f051efe1c3bdfec30f86e7a90fb064336e401ade8ecc6a3820a664a6665835bb00730c9c8fa124b9625af837afb8bc125ac9190ca2113dd62c2bf8372ae745ea97907e252dd7a5e696b999af93044e937404d49ce78fe0922fb1b86725cfc2c0b7cca68f1004bd38}
\pessHexLine{d0f0e28c5b912549a9c595f7019fcd1819cbcb6378636c849c14dc22f8af3e679641ffe9a2e4afe9d5117e06946376c10baf0db2e4a45e27844fc7fb74b4c9103aea52c760cc497769e4e56b9d74e6269e93a17d4f9dd40de069b44f20dbaaa53505c74e6aec83ee916b969ff00930b936b4b7a6a8534ffed23314024e67fdf271a0a2577cb1c0cc29bbe2f802b84907f8bb0289f6692f8ed712ee459010e6d8}
\pessHexLine{0695485310b158d099737f097b9da9e7c42c4dbd849af1098b4a2e2a25c39d4a866fa2849525a49e6895a7fcc64dfee7eff577feadf378f533087c21641c27caa64c4ef892a99dc639ef37035d7a8786f482f6aa89fa9acea6ac87959e7f5229818a08370c4098f10215361339a78e9f4eb7bffc419b3574933560e791bb0983e2b08d2f835d7c19dc8b2faeee8c5a18befe7daf7483910e80d202c073136db7}
\pessHexLine{044667ce328100703fad877ac86b8c9edf8350b0907ecd3b5f60c3efcae58dd4f3aae0d4606c75fa39cd5de293b53f1cd78abdbf68e0cc4b829b97bcd16b6a068802b8de8622124c016aededc3da4a8fde7343dfa1263d6e2107043fea7c79be85beab1caad9d3890441a536165508247af7dd8643cdeb6e97f62b5f6de2dee05edcbbfdf95792cca2c4fbb58df9cb710019639b19bb9c2c78ab3ab472f87c35}
\pessHexLine{895b30612c43376236594e9f7ef2596b74b8617467e934f32cf35fd491202c2a48775b6640e07d1a7677e54714bb334b400c9a893c875b5c498b580d812350d8561a9175de373a5b62ad5c69d9940e3ca0538f4605eb4465ab879d25b7bffde91e063d98190ae7ed6f7f35055aa129740d0b24415a1fa447f5bb1a25a44a980023a0e33e56ad04d78f0d1a6aae87bf96d8b445c0b6275e11687769db96b955af}
\pessHexLine{32cee53bc4003a9e70dbda38b8ef0da74d517360a32a6e3b0cee6cb7f8c58b4a86da39d3cab16663a9a66c5e650cc7ff5c56381fc4750d77af6bb8655ddbc3b46b05c3b802574e60fa89336addf630573a566182f7d1ed2fbf2f750a717ff69ac37035507702418b400146a10acb07e61d2e42835ef16abd86c78342ed0747b32ab75d410db4095e8e80d80f85a9b9fa857f082c6873b50269c7b9e5b14dfb91}
\pessHexLine{ab982d0adc6773ba7bf759ddba905671e33aaf2c7059ee7e07b7af96abe59d7fa9a82dc9b1ad552d66cbc622b8bcadaf4fc2b458a163d0222d7d9bdd928574f07a8faacd703ba5bbae98d67dc6fd95fc170520c2fa2652bb1da48c21087c6aa2409da5d62a2abb57c119c69e600b4abb41a8097b779be08c7cd3060127f53eb96371818cd5008f07f0787ea58a03a63e1d9399cffc39180770b37a024fd64fe0}
\pessHexLine{709f150e3a9ec47bae1a70685a903f695fbb03764a38e2863ea29514a149dcd940c85dad83dcd134845e27dc48e0f1a770dadfffac2a571b0e85c68bf9fe4642b0ae8fcb38ee7337963b2f982819e136ca361d95c49c183b172051f07863419ab342fc083b62fd543200a272b9808118f54588f1a114d624db2e617ae16e442aca0ace64bf8aa3d22e783f84fb0866408ad25f416c0e636dd25249af621a22f7}
\pessHexLine{1c34015d0eab5b97937a0d3190f14600b18c2fd1b34f349bb977ed5b8d95388f5ccad526f80a9c2939d1cf3cb79ece41c963b6c0bad28c49254506b68ebb146e4342b2aeb1a9b346d26513920435d47fdd7959f32f504b0304140000000800000021007768aefbc3040000230e000045000000757073747265616d2f5175616e74756d416c672f5072696d6974697665732f4d41552f4164646974696f6e2f54}
\pessHexLine{544b2f4f766572666c6f772f526561646f75742e6c65616ead57dd6edb3614bee7539c62402661b6923aebb0794b01274887615e92a61e7611a42e2d1ddbdc245225a924ceb667e9edf604bbdfa3f449764849b6fc979f66691040e4c7ef1c7edf3924bbdb66472a9f6931995a08e2103a7b9dafe07591601f791e412f4dc14f1ad068505f6112b1734c911b4ca090096ae8e53c9e2274a23d48458cd2207003}
\pessHexLine{099a588b11a184044bf3639122f47f383a3e79731cb15e61a74a9bee3c160c9067acbdcb58a6922245c644962b6d81530aaf0b2e6d91f5d24974a64526acb84213fdd4fb39ea25097d29190d063f46df738be613d6f555ccd35eecbe19db6d3f639fc139f2441516d4d8278f3739ed4d582038a82bd4e3545d0301f2c232769aa3e63281898b0f79a5945fc8ab383cadd030123682014dd96b0556e56d1aa856}
\pessHexLine{de28cddc22211d909622913a621aac45744c31d77a4628ab6816b82606cdfd08c59a47621794ecde372d782fe276aa26f45b67d37eef84892cde743b5fbf68efef755afbfb7bedfd2f5f5c46de03c93334e42b36255cd58d604ac62aa3587c44e61aac245439a57b4c53092687b45de7cb9b1ce372e284dbe890f6a1673d2dec34432b62277b1bfa626c859c00a742b22429eda4a12c0d1a3b57d72c6fbd292e}
\pessHexLine{6d20c52ce360ed6fbf5084d3ca2f97469f3886c6620ebf4be8ba5cfe64403f41e940171c00820dc943806ed0e527c33084c0a16bea739cd03ad486e6a0eb195d9092cc534719d5f8f54a3621183820a61a5a2661a2e72dfad321a60318cd884dc8a4f0da5688094a278fb875d9184f4ba83f408a140e5e02f1fbcf5849534a572e13539af5c9517ad426a0643a830b17daa53774f8d63cf1cb0aa9afe1628392}
\pessHexLine{5ec516715e96e6f99256392de7136cbbe23e3a391d403ce57242b17da8a556da66591de44ce33c0e04955b5b7527c017f03cacd50fd4320bf912792212bcda5750eb0c6fdf3acde9df154fa9298c25dfbd9195fce51e20106308521cfbe92a1e7cfcf0976cf99a4ea9b08a381e1a4cc7203f7ef83b8c26681db3ef5fb688f9cc9b8b299d9426a40218b2b9cafd927e482b9dfe319db3665372f0ddb72fbd871b}
\pessHexLine{c59f6a4418a8f158a5e2090e1cb973e67ff060ce739f0bee23eaacec746767a33b9bedf197d5a3fdd9d929137e9ab90fb0f7bc4acff9db82bbfc7e980a2b65d0b3de60a30a1de3e766a91c468aae6b3a2a5b1e525b8f747e53c477b7eef2292f96771173e5541fbdc441c689c5bd36bf924091da62f96a73c04212d26a115b7a2ddc5358f58db428aeaa746a6a57691b2a2cb8a5f143a5d20a3f75d6d1905953}
\pessHexLine{685e6835e51a820a4f724b379b4f0b96718b4fef882bbc2a62f96872213bf786ecac87dc96ce43da27a063faf64e92467f55d0876f71d1c65583a554e9ee74e9c22b21e7cd41b377f4072d9b727a044ddd2b8aa0e4fec275cb35157cb9cbe69de87b6fad8529742dfa1a78b5633d76215d63aa6258b9c95cef25c2fcaae8350543dfaa1e768291996599c7bb1ef58dbb4036c29521b7b397bdd108123e10c696}
\pessHexLine{ecdbea34bbb3b8c3ed4558ad7c4ce9c36db96634f3870eaf1e101bb6539f6fcd03ef120ae31e2c65e7848fa56a1e953593b33facde3bf535f0a4be09e9222a5b27f04077c444e57bfbd3357ea4ca2170ebfb8616f33c2759ceb44a22bc7103fffe53df259b6fe9cb12d3d4b4117b2e9c6367f4df0bffe7ce47fe7f504b0304140000000800000021004fe1b43b54060000e81a00003c00000075707374726561}
\pessHexLine{6d2f5175616e74756d416c672f5072696d6974697665732f4d41552f4164646974696f6e2f54544b2f526561646f75742e6c65616edd59dd6edb3614bed7539c61406b63b19a66c0b066e800374d87626e9a26d955d11a9444db5c255211a9246e566057c376bb17e82eb727d8fd1e254fb28fa464cb89ed386993622bdac424cf1fbf73be43d2bdd709b6543e2ec47064a815b769637de32b7a5126bcc7591e}
\pessHexLine{52374dc92d6a2ab8e6c5114fc2608fa79c699e5029135e503767f188d346b84ea988b9d49c98a684ebb81011a4842483f5814839f59e6e6defec6f8741b7342355e8cd892f3ae02c0b3af78220534999f2201059ae0a430c21bc28993465d64d87e16e213261c411d7e1b3ee0f6137493052323c38f83efc8e19aeafa1d753314bbbb11dd7dacf9819a5220a1f33c3c29ed0267c3e782283e05ee7b3e073dae3}
\pessHexLine{2c51a5a1bc506aa069a00a821dd2c79ce73a080e46c0ca2f52cab30c7008a9731e1b87043f813d21873444bcc04c035d261352392fecef4818a801471d5a53d08d0b006e35ec72c227432193d2850d67901279ca6d3469aa8e9d27adca22e67735a54ae5812a902e4d2f11eafa83353a1471275543fc6515189d438b5768f8c9e6c683f5ce97f7bf7e15ba944896718d34f326a2e761849892b1caf2d2b008b9}
\pessHexLine{d6dc231a605f92b6b194f0e491302e4dfb40c3a2d9a1a7933d9851a1cae188186a450a33b371cd0f4b2e11002065b12959ead0d321213e873119f3a6ab517f09e4ad8ba9e1539b45daa48371cedfd1e9363e3e129215e31e8b78ea22b33eacd4bb80f0e73483c80e33efa8e572b4494f50c5199dfdf2fbbc8dd0769b5abb5ec5c9387ff6c36ea1f2b633d9d2c65bb26b101fbde585c27097d6c92d5562236d78}
\pessHexLine{8ef9b35f7fa696a83d4341d7ba6bd011e11110d0de07e4dcf00bba0f391fb16887ce906eb769d359de45fc2d3b67ab995aaea6156adae1d8ae62a0cd87148d213fadac8c865ca23053f1d625c26de3589811a47e22b78b87df92066f1829998ee9e5c474dfaeae51ed748d44d2e787afa8742975083823ba8c63f811235872b11215c74d3b56e0ee1ab9891845c60cecf4598ec24aa6f6ab8957958978c4e490}
\pessHexLine{5b78b219685a40344c1940c8da1ea54a81e6e33328254d1261f7ea010e6398d847603576edca0ca2000a3e8f4d5fd5323f41fddabdb6bce18506270055b179710dcb56c7db9f2ab985f6a5946a348fd528f598ff873885317af7a6abf5ab93aa49a39a5a7e6a09a9d697902a2cf8113a2ebf4972b971e5a72f45ba986e0e9c8fc1b719977ef902e7d6afc9a5daeeb4ec1791f61ceb56a1d565b6a64e2fb2b7e6}
\pessHexLine{a443b17d1d564e994451aae23733a7b7bf5c69776abb73dab2d2d1d15e1d44825b036e595e7111411fd9c58fc3501f6093a23e93f3897abb4cadb05fcad769ed5550b75721ad939d946038489931b8ba7c187bab70afc6613753f99fcfea4905de02bbd726ce66e2c2a25e78facee163958a2621cfe769869ab7c2ca2e45cabe63124b429c8e5c6bdce691637ef20d09dccc5d1aa18956a2495a5cf01462897d}
\pessHexLine{e3b0a68e6365c20776ee48a8528324742a2794aa8b59b6eb0fa828447cf6fe4f5fb41dbabf46a9e9ab413fe5ee2760816ea8cb0833d4a77e1b9b10ba67cedeff55479ff281e918d5f14fb8ad9de7078d6e62a31d13aef7dc3f2b663bc79654a6b7d7b716a855058a9c308aa811ac63de1e1f224bf6f5206b16b5ac9edda3b4e7e290c3c6bcf610c6f0d214b6f477c1fa615467ad85887a90dab36bfd44e81f95}
\pessHexLine{904e01329383971ece71ac3d920defd6e93e34fa58b650a23cec27e950a4bedfc00e0ff538cb167b16d633e925509779e27ab4ab7650db160ce04602ecfbd87b5d087cf5eabe3af20df86e15fa4a5c0c2c9f112b0e2b09d717c3d1f4faf5ac633f3d39ac53d069ae5edd64a371df720e440506ce1b26fff91bcd2d02f145507735dc696df372355c0c52df7d7cef59540e555696e1829c3b6f0d0f3e59a3551c}
\pessHexLine{2ca8378fb3c3f802d036ef937a1c358a4ed6df0a7420c80b893eb142e12d657cef52c68f588411cef0dffeb060dc4407988e2e54a1fd77ae080911ad5088731ac32a7538b79f7ca2326ce2728355380fe72bd7e0f973c607d7f8166b6ef15ddaf556adbe0fe9821f567e8b5ad795cea0c55d3772d7d5fad4b15f2cc6ac00be076a3050a9b884fb0bf1afd4f76ebf0118efb906ba01de6c2e1665e6d2839a4175}
\pessHexLine{75e9a8297d334da7f17c9dd96d2570e7cedcaef489da52959e0b9d69e53c5db9519df738871dd7ee56730873c546d520caad37abff0755566b90ab54c1e55d12171df763e97f4dfc0b504b0304140000000800000021001872c3571e0b0000de3500003e000000757073747265616d2f5175616e74756d416c672f5072696d6974697665732f4d41552f4164646974696f6e2f54544b2f5265736f7572636573}
\pessHexLine{2e6c65616ecd5bdd8edbb815bed753b0d88bda1b5b99384db29d7482ce6627c56227ff13a040607838126d13954885a2c6f1a6bd2dbab77d825e14e8f55ef5be0fb00f9127e93924254bb2646b3ce3c90e924124918787dff9ce0f7f7277e83d95c952f1d95c935ed027a383d143f23a0bd929a3894f8ea388988f29512c65ea9285bef786458ca62c2499089922c7090de68c8cfc0312f1808994119a9290a5}
\pessHexLine{81e217d08a0ba2e1fb94478c9c7efff4e4c5db13df3bcef45caaf4b0188b9c311a7bc3bb9e17cb308b98e7f138914a130a2abccea8d0597c1ccdfc578ac75cf34b96facf8fdff9c761084f52f867673ff87fa29aa579bfe754cf237ee19fd140f3c07fc3c5ccf3ee0e7fe37d455e5014803392990a584ae4d4a81871cd148d08c822015741c675ea798841203301185cb0482ee02186e928199b4e203e833e4f}
\pessHexLine{5fbc3c235484e44c4ea732e2202c851ed036818987e46289adbd44c999a271ea9333ec1b45c3050ff59c4ca58ab38822cc9a22622a13014c27246976a115ce418ad40c8083ea85f4d218a191974c4d8d56601210fb4c2a624442634dd0501a5b0f4cb7a2f10c44e793a233c598b7e0a005b6b198fc362d541a90c59c0773c2354935228c5fd6c7988314dff3705aec924699513e6409889d33c5084f8df84c70}
\pessHexLine{3d0c33457142eebb831ff8c50149a31ba2e71b61853e66bec0b7f307820cc9fd73d739a10adf47fc47963aa229d007918a5031d079c6d2c79e9e83ae219f4e411901af81b3c03360056a26a426c09b88c5f0cd5aebdc99ea143439f7de03270e7e3f201f78308ce40cfe50c7bce10724a7afd9c7c3fb0f1e0def3f1a8d7dc363416396826fb0327deb9c8566522049324d2f22c4c058daf364c20439814f210b}
\pessHexLine{bfe5da70fb6dc202cffbe3fb14541d9344f14b03158b630a9883e6930027f2e93baa29392467cb84fdcd23f0f389a1209ceb21f9960baa96a714b87c92bfc50eb6652f90422b19114dd58c6968bfd281e452faa4b702f290b82efe8283993ffff42fd7d73cf7c9a195db3015df685b1bb010dcf7cd9488cfe2442fc991110382de38aff54ff0b36fd862251dba268454db909effc15a00e2d94c2a607a8c3af8}
\pessHexLine{106958e406e883a647607790012eb21965ed5cfc5a405b9a82bd25faf426b44beddfdae68796e42bc4ad188b78a9f9592eb6d6bc6c20dbdc0a28da97e45dc9a239324d932b4fa0a49d335a59812b993e1ff246ad5fb57aa2d864c16c8e14800ee40f07db029e76198e7cfefb3f8d981ccc1e8cf167a94c0623a2efc79011a799b0c1f0e80959901efeb3024cbfefa7304c010f86c57b7df235362ef9c56a6ac8}
\pessHexLine{68f2be34d2806074432913397d26c6f5896312670249b8f7f9af86ba091846db61581f701b1a01556ab97720cc2837cd03e724750c56636d9b7be69214bb4522bccbc7bc19347a753edc6900a89d25556db6e1456fcd71e8adfa0d2552444bf29eb6380f0c3c51308a4a590922f7664cb214cb701c6e3db408b2a8a33885141aed1d4133ca35d1135be34d65946df4811a7defd38631def0046ade6bb2e60e19}
\pessHexLine{a177393f2b3d8dfa4d6cba53e4e95ea95f977065995755bb443b9a40c91c9690cd5facd2f7a0997a834a681fac05bbc19a3b0f2ad41c63d960d6974dd522aeac5eba8517ea4c3e398bba42d04cf9b0a9d627bda29c14fdc2706bf25040bd64226b862bb0340b456be33f3c7ed254ef447c0a8ba09c803575af4dc0d5ac531085d66aac25ab935fd1d6743454ad03b11b8157f23af66ce064c141f83b20cf803f}
\pessHexLine{667d872c9a846c3a6861c29adbe7ebf3bdfbbe2c69b11fd787a71e9fc29bcf3ffd9b981d2041ee1116a58c1ca0b71751a02d3ef4aaa25198005e1f58510756d4d6c061c92e0c57e0f1afe447a6244ed006e50a0e63d320cd8200477ae2f4a849c09f424a31890a1b2a42bb04a88abf0d4a424925cc9444c15aa92c59f0a824b6f4111fe1e3b8ae68a1e3d3bc021c20417c1a86d03d8ec7c54ceb70e0cf9c5e32}
\pessHexLine{329f61d4caed8bb637981319b3195d6b2cb0b16d86ebc98396c67b42b194017688fe15519b33c1661355046d30d78070189d7d98446caa11e8e285dda80534c79b417ba598356a839d573b4583ea7e465966533a43ed702a128cf9e9979ff38d0f704dcde22296fff2731166ccfb22b44cd0ed7af75c4473b184d8361113333daf8456dcac1d1288726a4984ddb00da454003d6ac4718759331573516caee65b}
\pessHexLine{b17a216d1c9bd298471c774587773d3b07adff729a1710132b7662f641ebb1762a832cdd31dee600e47d5f4919f976142b76557bbdb29b8c18828d2d9e4a80b07371b52aa5203af62a7b613b2a7e54e280d5b51ab91bc3739b26c5d6ccbe9429f66c16a5bad0418a755fb1813b71a4471ba01f2195cdabe759a47912f180eb25f29f7d041295cb6f015400f2b2986bdc18060ac3048ba746b52c73f3440f6b1e}
\pessHexLine{b7319dd298ad53392549042238eec43bfeca6478c135b1954985bbb9d02f48dd5588d999b99d6b832f4bebcd55c797677ccd12d7217cbdf0dc99f527b9ff0c1740707b2a6694801426822833f5bc3b3b3245149ed34042690bd168f53acbdb29dab37002489dcae24ae19913a05b68deccefea8e89d9f4d8907984d7f16063274e35da253fa45c338d5d2a9a8288a40bc692d6e4e9a8be77e3e425fdd5ec53b6}
\pessHexLine{cdcd59a37ed6706d831407b22b47796c5201e400fb0e0a1d7a91a274aab73b4e911f6edf6f3ae585ddd3429b159b33e2edb95461c18a4b3db6a7f460c4fc35d831c12b14d690cc94b5894ccd55066bd7164b7e293feb64cf6ed9f2e66c77430eb8bed9ea162075781b36495dcb23c3e5df6d4d0176f98b8febe9d5ac88eef5ab7b49a555965d93c759840f63e40dee40d83573dbce51db44d6767cf279943cb3}
\pessHexLine{7d36772ad54e8b877620c00a8d968ae35a90a0579e19bfd35046dbadab888533a660e0d4963a200fd7aff0091c102fb2585774a5779120cde6574be62b95561b08d3e4373e24d6b033753aae6a50f004050f4a4c1ed7d128e29485c56a6ff33e33a129e029037030f9b08f5ad14ecb908d506c8a200e895b255fb79ab90467cda91ca6efda6f303916b98b4c0599cc65a61632d9b6132ba6239bdced2a13f3be}
\pessHexLine{b31d4bbed311d5abb06c6dc0095ee36ae05b676c0a3aae6353906b33348decba11646e916f6dc03633eff842e6c50231b1b0846b41367771d144bcf30762f8f0dc1492f6eee0f9480c47e77951d25adba3cb5baf4e27723ad10b098a944cd09b8bd5deefaf623d46c803b0201af021f9fc8fffd4ca831baf8eaea0d7c8e935aaf0a265913bd8b0c61aaf27bac6fb9c31d541f92a677191d316a5b8ddac55664e}
\pessHexLine{a8088d52e9a55982376653c72cdc3ebdda75c766f7fd3591a85331bbe2d0835be25047b5720addab53a861b937685f3c8cbdda694cd3490c4aae9c3e88e6c3871a13eb29af5c6560e0b141fc42c22f2cec223e5d428141ce1f89e137e75b7263714fbb3b8dba95618f1caedf94ccbd63ca2dc96a75f352b134682f02dac16d2ce1b680fbf07c7372dd05db0e755d0147391aef96b24ba2dad85f07b6b182d827}
\pessHexLine{fbeb39980b0d1ae0d56fccc2185065c2149a0a3fdb549c1f0b7045022aa4e0014aa04b99d97aa87ef7d03599a4cb54b3f8fbf023de04c1785d2d8b5e6750b39f5a312bb9a665df5ff53db2078ea0d32caf288a23f3b97969bee3e5246b0f2e42f611c67ac6856b8f9bc2f8d20713f61b0482280aec5eda0fb0a698cc983e81e9c087fffdd79ef1997f71bc00ee06b0b05bb0bdfc7073bf4037049e95d8b5b2b3}
\pessHexLine{7429c57738b8f85c227ab311d6fb562ce2554e862d90e6384294ae33e4c95b2a8b9dddbe07e5f32be613ab94b09f9da7543fda735edbb3915776d035d48bf8b382a75840e2b211669b649ae09ad1fd9f9fcd78176eba01ee7ccc9356d8ef405adc0e7dab9c8e26c061ba98e1656d9c46733437ea6616a388e731119a5f1bff6fc9ff01504b030414000000080000002100b915286bfd08000027210000400000}
\pessHexLine{00757073747265616d2f5175616e74756d416c672f5072696d6974697665732f4d41552f4164646974696f6e2f54544b2f5375627472616374696f6e2e6c65616ec559cb8edbc815ddf32b6e100490c612ddadcc4c263d2303ed4e2763a43d6e77db2bc3a64b64492286aa625715fb3193d906c92e7f309b0049be20fb7c4a7f49eead074549a424bf12d8684864bdee39e7de3a557a388c4e6479a7f2d9dc40}
\pessHexLine{2fedc3e860f4253caf327ec65919c37151807da94171cdd535cfe2e882179c699e412532aee0b864e99cc3283e80224fb9d01c98868ceb54e5136c950b30f87e9a171cce9e9c9c7e77791a47c795994ba58feab9e005678b68f8308a1632ab0a1e45f9a294ca00c3253caf9830d5e2b898c5e72a5fe426bfe63a7e7afc323ece32fc2645fce2c51fe367d75c4d0b79f31e5d2fb896954ab9eee8fbd2e4457c52}
\pessHexLine{30adf39415f1b1cacd7cc14d9e46d1c3e12fa25fc2e92d4b0d0679cbb3e14d9e9939e86a62143ec429607287f8e1ea742e6680f301f39347d10bc4a65472a6d842fb46dc02865d2b5680e6c574980bf7bc0c2120d4dae818b077ae10e28c971cff0813e992a7f9145749c3d388951fafac14ef5c20bf6645c58c543464ae21472084e133e4b7d9cc7223e1ede88d783b801b0401980059d24b5cebad54435999}
\pessHexLine{b23230914ac91b98e4268ebebdb8047e5ba23a7253dc012e48db1585a83c2038d7542a7c83f3e3624ba979f40afb1e7e398092955cc586df1e8d0e7f331c8dbef89a7a1dfc760057793a2ce40cff074c8757c49b6bfcd517c35f1f7ef53ab6ca126cc135aa9537995d9702369322950b0c824d50b29aa78ea86ba672fbe4472eae7325c502e186237886e014fca9cc7811f34569eee227889c2a153796839fa2}
\pessHexLine{482239708aa3663c7b8c88fc81197e893cb917b5ac7039d20a4b93aa8670ee73ce82e5689823cb087986bc96054542af5cfade489591d0724cd61bc5ca12732fcba753aeb848790c8840c6a74d3a9f39aa7e1418c577ccfc043d8d9f2ef80cb585c480e8af7e85a37104d8283e1c40efb29a3cb61cc7a41de8ddfffc4f1d8f06806fef7ffe17765c367822681ad1efc7989c7d171bc93e6802bc66503e4e180b}
\pessHexLine{867ff10f8112948472942436a650538a290c542069d400110dd1495f022e7745196ac55ab42d8f43d41b235a1c306678f306cb5d9a67dc62138f6202e41b7a8ffff073bf11338e4da5b42a0ce618228023624a50d082994a614764967817a41ee45e4e3b33d0465df0c5828131df6f849c585d2494d9b8321f7ebf8d648caf3dc2be0f664c91b98f0f0003465486363e8a0e7ee51f1d8d517f38968daac1bf0e}
\pessHexLine{9f12924a52d087abc46a94eae13ed289222c7dd79836e0e26dac35513cc54a67548593ee0e7319476f495a93324b586c248e029ff9c8c6b62b84f7d4790b5a7be2b0b2eef7c00071f4446fae65370e75eff65090725d078244a148cf95cc627e6bf0c17ffe0d9826ee837bf9fb5cf87700e99c89994f869d682de5330edcd841d40dbcbafff3dfba987eed6662b49774f308df7cfd08346ee9f00ac188317948}
\pessHexLine{79729a14c64e96eb331c690dd7942975f75e988685b878eefffaf78ec0f78225686e4b74811f0ff8e6f47b32308624da0bf19d789325c0767f82292b70671f3f0a89831c30900295f2eab19485cbafc4b61a10a8f10f5cc9645115ee1beee5093d798d6e016b841f25804124ba097ad4584893149c689d2d69eddb65e0ca77af821ab969a5e0b486ee59ed783ddc65e582cf18aaa089f54a81dc48d7b035f99c}
\pessHexLine{eddca95c315ed55afb6e655bae0e0bbdee1d708fa476156b5b6111c4b56b1cd2bcb7df1e884dd614bd3d4de2c33a516a22bada8dfc14b684d4e5a323915de9202d2cb7656fb68323450486d64f2d0db7e6571519296f7b8544b0705cb25ddf5b53d9e6b0c8e8e90699477086fc41afc50b428fd343da10d12979d34194e7c8137703897eec4f086ee5276853e958d534d3619d2873e71bd1f482b991e8d2b922}
\pessHexLine{e74871e9b6c59ebb534873b916a997e8b3d06f9de42aadd0acd52e95d644259517e08cafa7a9f7bc424b76c6eed0d6c529433b6d7d5c33bed89e406897f54edcc5ebcf410ea3f65192be9f6c450b019e4e4257505907c31a6ad334a4de733a5fbacd5c6e106c31d8427218e37493ecf06a3bd74d336895d8bd700a3638ccb723f1e0f02d5c11a87a5b449f5a052d007c14357492135471511fc0ed998963f73a}
\pessHexLine{cd67b62556042cd5e8bcf50acae803a9eb1dd865769aee040b73b98f01c5662ea61601637d1eb71cd196557bceb016cde96b1827f1324996036f948df6eddfeff918c659e8e08210eded07db7686d784d3bc76bdf34ed003511e7477d4e66b9063426e5c26ac22ff6c93ef5606b66c9d4bc0b688c732b265537d3766d6737cfb7ebd24284451f3b3addba0c51874fb8d76e2dc7dd684693ca532cc8bdc5419d7}
\pessHexLine{96c1fc87952a34c0229b1695cd65c50b776a2de7e414bb73c58fa3779499f8a26ed7d83d56d419ea153e6edecb6cead7d69430afa507aded4c5d5acdec282f1b07e4257f6d4560752d4d4037aa77cb75c64a09471cc96be4f60ca8385af1dcf6de9d0cef0e714b696e155a3be4beee770bf3c309d896a6bd6d35a18d10579a7092d25fb3695fe6bd75104ec9a9ac84c173b9f42eabbe69ad778f48f9cb63babe}
\pessHexLine{c4d30332e6bc75259c45cebaf3c04d92d8499644b968a732addc1ee2868f4faf69da5e7ce577c9ee3db81fb80e7dcfe9b4e36671c3b6a750cc698a1389a52a1c3fbb47a87799d6fea12cdad3b73b726d4e39d830cb768f5919d655b3861948ec240e333a93e96ae11e3dad0a933b237437b0262c5eb0325461ff845afb27af9d10dc354bd86b9a194ac9b77645574b42d3cd5cbd9785bbe7dd69f9ff637c6b26}
\pessHexLine{bf13f361a47d89ef9e79d069aa976ffe573ab8e48aeaefba00ea435433f75951f85f51ec8cd6b0e05bfc3ea9b219375b5ca29d25093563b33cefca4c2c8fe858c768021ec0e7f019f51fc261dfde3bf86fa33edcffe51fd1e69979653cfb8b0fcfacc67e67d7de9b560212183fa2f1c6f5a97bfb4cf52554b82892cadd0f346f5b3e24f55b48271c12c2c19359703133f39a4f777d032bc6b62116109f76811b}
\pessHexLine{c026156eb9fb2fd54bc4e9492ccfb4939542158eb6f43b532e1a3a5d6ad30db4ac526dda6cdd33776a74cf5ae2b5baa79296f73c38433ec577743764af31041c02a70bbf03ea442fe9bef8c0bd3a70af0e5754bf6b851f49fd1fbee6bdf2e72356d00f49a7fa18b2239b3ee172df2fb996e7a7b5dcc27a6eff6cfd49f8bf504b030414000000080000002100c49a9efcc7080000172d00003e00000075707374}
\pessHexLine{7265616d2f5175616e74756d416c672f5072696d6974697665732f4d41552f4164646974696f6e2f54544b2f556e636f6d707574652e6c65616eed5adb6ee3c619bee753fc4181444225da2b6f0bc48d03789d4db1a8bb496c07286028c2981c491351a47686f4da0d02f432798ae4a24052a0f7bdcfa3f849facf81438a1a9e146f160816c80616f9cf7f3e7c33c383b177966cee395b2c53180443981c4efe}
\pessHexLine{0c5f64213da764e3c36914817a29805341f92d0d7def824694081a42168794c3e986044b0a13ff102216d058502002422a02ce6e908ac590e2fb398b289cbf387bfef2f2b9ef9d66e932e1e2d8ca822b4ad6def8c0f3d6499845d4f3d87a93f01408aaf04546e2345b9f460bff73ced62c65b754f87f3ffdd23f0d43fc95c4fed5d5dffc0b4ac2244b3def60fc9ef707384b38a7411a532120990352404038bf}
\pessHexLine{47bd8364bdc95222577ade156a27d5a571c8e20588d7946e80dea59c046837d10e18bf4e7808225bc33f3ebb801b3a4f38459fdc522ee422b4d04b369493381c53641fa2e14a980f923d8bc32c90d26063fc289453ce5e7e7635d6ccc657c97c9e440c500ee51e8b050b294801f720928c07146ea22458c1351a72f8e1085eb1601c250bfc8f18278c5f493ff929bd3b3e3a3c1a1f21d5d1d33f8d8f9e7e38f5}
\pessHexLine{956b63b2a602c345cb1eadba11c992dc413718334103ed27b42f86e7dab8672cf5ff4a527ab9a1817ef192a4fe3316137e7fca59ba5cd394059eb7e1ec16c9d0bf73eb767aa9cdf9268663b9ec5b1830fceb534c94410c6378321c9a9f4870e2013cfcf033f36f4934829b7b48d674411e7ef84f0def2bc21734edcf1bfe084f6af84774bd2655ed67319da51d64a108d8b19cc1c3f73feee88c8b4f50035cc1}
\pessHexLine{e29427b0c4bf96e496c252ea87ef82245ef053be902294ce9222589278812cd58313b0c60049d542245126d5f8eb99caa97613ce99c00ee1883e0c54becb228825b574eab51fc4099247749e222dfa7ab0632cd20e5465d51328c13048d3d53932ba90c4b39089af13f40f2e99c16c3892347e6a4ac7cd3077ba94e8d2a8786f0436ab6d885e525fdcafd7cdeaed456c68e4bf0ac98ed2a52c44cda6b539aba2}
\pessHexLine{3c9376c9b8aa50a3335695502bf9360162a410f8f7055d60ecb1cfc9273a194a1e62435f4a1f20c546e74825b55643104338d1b6019b639a9feca4fe4a76c3d8d020ff5d0102befa0a9f37057835cc49df7fdfb282c698db25b9f3814638bf5ce2f3da34f5e67081ab3af2d4d46e6bd1be4d55af2d3b2d4d8f7ceb45bb5f6aa25a435f26889787d7e5a9d696b1b24182e6d6a15cd9688dd246461d7371864cf9}
\pessHexLine{6bb8c60566045f9c9feb5a7186c1250f4c809b7c30451281a0069238ba57e2ced0e2f30b256a04c56f65da08584a67f4d5cc60b366cecd756f583c46e197dcfe862a7f57822efde6c43055bc55c42e4ed52a76d8f3ae8c7f4765ac53ffd1eb98dee1dea05ab26e1bdc6240d4e0b117f12de10cc179b95e13e48fd03aaa14a5d67565c9768b163ee7c94663b2c1c377ff025be223e78cd3b52a2b55a1c887efff}
\pessHexLine{bd5d9f5611ff8924c09d86502c343956694c52dc4a9ca95dd6366df173a27eaa25da0255ad2874a2046a5e7d84d6bc1f6882a2c129394dcc86f0f0dd4f2e57b93a499bafec9b133854cf2b1ed816bdd5b89a081b0caebab48d8f91d93766c3da696373578db4bc625c792c6a33796beb31584a42476d14cec455f98e478d9be32eddb5efe0d29969055546565dfe9514ab0fdaaa085a738696d9e5534cef0e71}
\pessHexLine{8f7e6c94db56539199dd5f4e6c8e128ebbc162eb844193fa452ef5c9266db9b545832362d05145a391b45243a29467740a993a75590aff894b7b6bad49c1e36ef0a1d5daed90ee61738941abe55abb913a5889e88cd379d4ea016b91f5809e4cc7d071e7544afa55a7eeb5eadabd562ddd6b271db4fef2011a39a909f3765acf54293828ddc58139a55848d860d0b682fd05b7a93a45d12d558dfca541198e9d}
\pessHexLine{b545ec8a079f471228dcdccf0222a880e5ca1629ba14dffcf2bfbc7c93d7f8ea97ffee7499edf2dd525347552e1de5493e32b11ee5ea4f6d6a99cc5aae46e5541dc1b32489fcbb84cfe60423a7e9b5b635313a848ffef2719564e2205152af157f750a3a2d1bbc4435d1e21ee6eaa8c875d31a4fac74a4d4af4af648942675900875a64f6c7334e735a1d09e801e3a82de5e67417da9f706f688473b34fa6173}
\pessHexLine{755b35fa0e81ee6d7798773493e4f94acc9c72132d29603ba53656cbda3dc4a98709a54d8ed9055e96f640bf49ea28388231b4cd4816805baf192e31717534af76e4a6ec79abd0ad654bd80bbbd5a5eb9b19e4391c9bbf431cb588a38307267bc0e84733533f165910c806f94fca13fdae3422a1f0c4a4c6130e88b07daa57c6085ba3ea325b3fd7578f2c89cb63aaad45b4b9db6bbd4b3133a05317ee102d23}
\pessHexLine{71cf54d5656407bae3bcae53c796a751b65dff5a1756da70a509e7a25c1db87bff55275a6fa3ef362fd12bdadaae3d5d4d6281c514a409d7c04f5f68eac3b50212cb2316e799b0a2c36522bb4159cc549dae9358617c84cb8e0855607ed1074a331f571698d3d25aaa027fba60260acf7b406b6b2161384303d0d838a0d1d44ad0cda3e5d0a4e47a012b6c35b94bda361f465136d28d9a4db79cc7945bec91d5}
\pessHexLine{8f55f86d952c6ea0cdd64e27308381bc7ba677f8778e5d8a78aac8b0ed2018a262b7433fd82572e27fe71e203f05283df860ea968181de434cbeb3a2558f1a41bfcf64d6e16d83837d92d2758965b272f22e2b1f372bbd83f1182e53820931c79d85fc540b3baff9c488845f93806237c77e44e3507ebe2480e01ff60b27f38d51b61eebcfa390c287f181a7671422862fedbe457d1ad57d3ae558b8f3d543fb}
\pessHexLine{69ff1e10383fb6d62ae5f0b4fb19ffdb3bcbb77ba25607962673f1299b8d9b3cfa501742ae63ed9d0b9747bc72e971e9d2e9daa5bf991d2f41f6c8a7cab64f60934cdba197c669a59be82a5ada19315bc7fc45ef508c1c7da38c4b2a3dc96ee1d403f61b09d305c7aa1b9d4f6cfcd4c07861bf90ac424bd96e4ee4b76595ab59977fa563752434f13c8b7150e1835446084e3eae85dce5d9a6c8e57c1b163b8f}
\pessHexLine{e6b01e6a719db3d36c0bfae0e4d2d1b18613caf5d772a6ba4ebb24f6f3b6e60fcbb14611d6c36e21cda77729a886fde3aa3c79b32a4bf61e0645fdaff10bd8ff03504b030414000000080000002100d683bf35da060000141d00003e000000757073747265616d2f5175616e74756d416c672f5072696d6974697665732f4d41552f4164646974696f6e2f54544b2f586f722f436861696e2e6c65616eed595f}
\pessHexLine{8f1b35107fdf4f3188073622d9bbcb51444f3aa4505a547194f6ee902a55d7c8d975b26e36f6d6f6e61a21249e50fbc637280f48148977defb51f24918dbbb9b4d76f3ef0488a2dedfc46bcffce6379e197b72d0f1ee887426d928d6e0872de81e763f85475944cf284903e82509d8870a2455544e691478e734a144d108321e5109bd948431856e7008090b295714888288aa50b201ce621c343e1fb284c2d9}
\pessHexLine{fd3b771f5cdc0dbc5ea66321d549a90b2e2999789d03cf9b88284ba8e7b1492aa40682101e6584eb6cd24b46c143c9264cb32955c137bdef825e14e13bc183cbcbaf83734a229169cf3be87ce07d0877849434d49c2a0562684188944ac22378fced39843161dcf32e71d880a53c627c04ea9ad2149416682f90e819c1071a6d48336d56a9c21c1245b802191a6ae4202452cebc8c876282138941d4b6d3180f}
\pessHexLine{2592b5908c629d6cb41f9952644261c0b40a0081e0402a85182a6f2892445c3b4da1ce480223a211bf348c0f85043aa57206d72cd2711bffa13404481c10b81672acd02dd47b82bc1cde6ec37316761231c21f9233d6796e480d347d71d2bd7dabd3bdfd59fbf8e8a8737cf449fbf8f8b0737cab7b15587f7084688555ddb0ca3d4e1385f50374b442e2f191e721e31ceee2a388465f301d7c85665ca434f4bc}
\pessHexLine{54b2a9b129a243e78b0b9149d4f23d87137840f40fe0337c750f09f73974a0db6ae56f71c2a907307ffd860553a4e663386ac3600662424764fefaf706d997448ea8be91ecee1ad9099d4c4815799fd3bede410f8a87258b19cc5ffdb28413179da2569cc9b89602627c15932985d860c267a1e023d9932323dae2343350021fa1b88214382d5f778168bb18a7595356ed48259d329129f4517f67c6ac259595}
\pessHexLine{9842aa46b410c0b29d8555244d9399c54e5fe83af22e2aa8a23faaa32e3d6b36d416bf366c3ff0a9193471c95bcee541c8055a90d0a136a6f0dc98023b4aaa3d2b0d6d59267cadc76738c5fcf623a69e09f41e4eeee3b7dfbc51ccd2ba4df7f9944886c166acb086a172818998719227e40b6d569cc0391d31852948a11d0ec4b85ca1569ee3db8752a4ce5c7ffef24728c8c26c55318eb502834dc1a995c886}
\pessHexLine{30b64e99bffa357709e6256e9fa19cfac212e9d3a74b9c55770a1abe34d781a709a6c0f5025b307ff95b13764bc92af8a6e10577adc6482e99ef2f6a421ff94b179e702c3779a3c6b7f5457533bab5b199b8e2680e4d12fd7111012d504ba963db4ab7d0f71731326e05d61023270f43cc224acb2cc48a84efdefe99671b56a8313159f786ef3704948d9e624bac89a1f186181ae7e4dc288a70f1c2b853e85b}
\pessHexLine{49f21a9ea0a83b88ebecac6fd4d6f1ac62c04db556c595953a98f5433cfc2888cdfe6345862b24d83948a4ca064ae7443a284cd33e7dee70c861d286580547abfa97464b9457b918570134ea7dfb07943ba30ccd1559415e2aaca7dd57eed2c6d5c548b79ced326e5535d9acba047c43d5471b540f5075097193b918a24142fb920e937c232cf1ef8ebab16ec3f2002907ac87e2417b5d49bc2a7c5c97ca72ff}
\pessHexLine{b1658f310b2d4f9da6d42f0c59266951ecdd177d81873fb3d3fcbc54425c44c9621f26b4468dd5944f44a00e45423faa4c3c5ac9e816c812eff56d8b225658429957cd7a1a1dbd93aa9ccb8aae72c42a5b93a6eab9fe9dcc53ced6bf2151e57b47055d246a73a923ff814ae736cb7e35ae5a1ddf57baff67a5bb71ce6fac5837af56fb55aa7fbd3ed752f58602970f6cab70008a4dd2f7c5ee7db17bd78add41}
\pessHexLine{a703582190287d2de05a22b3955e9eebdcb9661e1988a9edbf81e0144c6730cdfb9ccaf6de9c9a003a079eab9c88fdcbf262f858c8ea05bd7edd764570eb45db372c9de13af0a3aa70e3462bc810983b022fe36b2ee28d5771b5cb1d5c155e5e73fd56c5bd7ba79bf73ed6345ddc1745db85984227e8a66384c2effcb8610e24657259aef5b5182a13950b5c2b606bd036a4bfab66e158f14ae846d0d28e311c}
\pessHexLine{dce751669ba395fe95df649cb1ca59efa81f661cc6a0ecd1070f56a79f6f6b59388adc82312e692d3a6d8d641eeee43bd348f4ca90ab46db90a1d165839bf059116ba63f9d77cd5d10764c033e251a238583cdaec8b7724230c603db957744172d7b86122546aa24726623d57c3020869836956da0e3535a466fb41cb2bd35115b1e2a5563272db6c84e60e74ed9dee179f34ed90ebdb21ba41fb22d5eb7b6e6}
\pessHexLine{f64d11e49fcc1015ff1eba14317ffdc67ab50d269afa268830604d5f7f25667bfb87ec42dbde914b5603b7827c397e1dc89165ea041ad8c3526b980dc4f05e51581d5ef3c90692dbaa644a73c0c3ca97cce0494d521bea19a0ed444bf3e19332e76dfbdf254297f74c9e9cfff4738ef0aa48161baf5f7ba763039be4b857933264f6c3b6d81c4c9daa3c51055dcf436bec9f8d9f64fd05504b03041400000008}
\pessHexLine{00000021008edf5d0df4040000e31100003f000000757073747265616d2f5175616e74756d416c672f5072696d6974697665732f4d41552f4164646974696f6e2f54544b2f586f722f5374616765732e6c65616ecd575d6edb46107ee729a6e88b889ab46cc3456dc00594c0098cba4662bb6881c01156e4485c9adca57797b28ca267c96b7b82bef728394967971445518c7f52372d60c8e4eecc377fdfcc2e}
\pessHexLine{b703efa52cee149f250606910fbbc3dd6fe16d19e329b22284519681dbd4a050a39a631c7ae79821d31843296254302a589420ec8643c878844223300d31ea48f10949710186f6a73c43383d79797c76711c7aa3d22452e9c3c6165c22cbbd60dbf3721997197a1ecf0ba90c3072e16dc98429f351360bdf289e73c3e7a8c31f473f85a338a63729c2cbcb1fc27364b12c8de76d075f795fc34ba9144646a0d6}
\pessHexLine{20a7b5134a13a4882163f4404aa00d9ba1f6bccb66dbadc082dc03a4d040481164f216581c23694eb8a1988c748091b5a10b29622e6655aaac40e8e09c8d36da1cd59d4da4918a12d3c5e336cb0d02bc9026b1364836d75e22b318a6520153b4ab1801ddf298246c30ab3559a0b22b64d5a0867714e1f060cbbbe1118530a33f56272cb8b1390d0d2e0e770f86c1eec1fed6dece7eb0b7f3ddd6dede30d8dbdf}
\pessHexLine{bd0a5d3904cb29401661bb0addd493981491cc8bd2b009d55953de69cbf3c81f01c7b41563fc82a27a4d6e5d1418795ea1f89c5e882853c8706a7e962a868180433863c6a77f2dad6a0fed824db3f081e48ee0e387dfad264980f8f8e18f354897c8cfc374aa0de81a6a59507e4f88f60bf8b586fd0d069c9e5e11cdc952003bbe5fbf5a3c0f2c220fe72c836f60670b2654a31c676c0d3ac33c672df03117a9}
\pessHexLine{cde01cdbde1316c0ab52b8d486272b919657031784b03e1c912d52216a29e216a490d01b2b8aecce7a17e2c2d07bc20820b1de917c24c54c8dd4cceddb35ab11254c10819b10e008d2e69919a74c622ea89e649d3eb9b475169be44d4b41ee1f7d0f4dadd722e67e7f95ce9f4e804f5a5e31a2cff47610c085eb7229108a7a502edb7dd5e55b55ffd23cbbb5a65dfbea10a8c9aafa1b73fd46e12f528d6da42d}
\pessHexLine{b7079a9ece71c6b5411a23d6d325e5c49217835576b81fce90f449ba38251d18140ef6b51b09a4a17d2ae2a6826e3853d77c43a4b2d4c96148b3ed84e6d70599abd3d314ddbadaa986f01d0ae1d8f4a636bd14b8d57032e398eb5412693bb94efdce6b1dc6b821f53d6e8dc9f7b19c5407d8584ec78629bb24b06990949e70c122036718eabb3c87c1a7dce25d4fba14a8d2a72d1522ae917cb3474533da35b0}
\pessHexLine{89a4b6b38bf65c71d3be8705f5a9fc341ab4a8fa281ed4c5e0d3bac38f60681d137d48ba16c68ccef8419f00bc7fdf472c7f83591bbaff536a4deec611dd75342436d54d8a68e7af3f41ddc23b6e708c3755c726fcca39f0cff8d866e4128bc27021acc7d1124edcf3c3d3bca940da9ae75558ab59be9ce6dd202b422ea3cca8b2e9fac9571fa0155ed03dee561e5ab576c6ad0f0d455651af8ea996e30d78db}
\pessHexLine{f95a64e9f6d28ec57ca80c55ea97c47922c7ae1fcbb16bbff3ead7f56d8092eb25617b2a7d3f5abaf4a9064bf0c64259c441efa5c289f8fe66280fcebe7bfa8662f2eb11d1d3e59d0e0b5b397fa6a67f8692b406e2e001e737665daf8cefbaca41da3e4ad2abd54275da24edc343f345ebfee03e58ca2cdbf864583f2da84b58f66fdc1aa635f017b93764ed12abcf19e9a925e47f772748fd6e25575f90dd2f}
\pessHexLine{3d074aeed9bb40ce4c94d80b68657ff336d0d4f7f9ef03bd15ee6b802f72be3f3705aad23d6efe3f64fd91b6795b3849f9bd133d25d6904cd7c0a3b86627ad479c723ff77e99ff0d504b03041400000008000000210075bd4b71120600003613000057000000757073747265616d2f5175616e74756d416c672f5072696d6974697665732f4d41552f4d756c7469706c69636174696f6e2f416363756d756c61}
\pessHexLine{74652f4769646e65792f43616e6f6e6963616c53746167652e6c65616ed557db4e1c47107d9fafe8282fbb093b3660d932169100636409db18b0f26039ebde99dadd8e7aa687be009b281f90ffc897e54b72ba7a6677b99975145b0ea00566baababcea93a5df56090ed996666d564ea45afe88b8d871b8fc5db50d221c926173b5a0b7ee9842547f69cca3c3b264dd25129425d92153b8d2ca62436f28742ab}
\pessHexLine{826a47423a51922bac1a6195aa85c7fbb1d2240e5feeedbf3ed9cfb39de0a7c6baadf959e29464950d1e645965caa029cb54d518eb85840b6f83ac7da876f4243fb2aa525e9d93cb5fedbccb5f05ed558373a557a6ce778a2254414b4ff9812a6b9ae57bd25a45f6bfb2666a6f8d3e0a6e5a9a8b3acb1e0cbecbbe17a7884f163e488d683dd91ac7ccc4c8586b2e8080ececc0a8705e4e10dd0b63c585b1a5b8}
\pessHexLine{50a59f8a8f74e9ad143f8acd8f6b0c9733c116f8151af8438e9f01f652d513e14040e18de59559dafa116c7813c044290a03c3aa86df6e4dc8bae4cdfec20869470a6b2d7c534ce95950161b4633b6c4c84b2bcc78ecc8e71c96a54aaa3a9ecadeaae48997761257b47860070ead1a699533b5434c7e9a68cf5a589249d1b459e4049d13dc68a31c2bd2a5a04b2c066e00696480c9c8ca1af1b83c3b9de25c46}
\pessHexLine{b6a252212ea1e5cc048f436b0ff7dc7c6f17a941d60201cd5ebb67229268b346cb822aaabd50253ed538221b91600792df097d4618c8b40e2e219abd3f587fb2261ad990cd3d5d6e6d3c793cd878bab9b6b9fe74b0b9f9e843ce595ccb8a1c2a8396d36d951cc3565347308397231d5d29e2c22c3b07bafce477aacf95353507b225de5859687a654ad239558d9fe52f235280daf3117f649969a816afa5cf5f}
\pessHexLine{a84b2a7fe68cdb453876762847a4f7711e2716ff41e5aef2e2001e9d3454c4141f88fdcba6cba3393457b325d263ba220050a829318978453ae33eba54cec743223dcc4a2e005449481d899001883ee00dbd540b5bd1e37e26f0d5e3b382c3b317c8abde86f8a55b858ae9e363bddf877e21f7bc64507859bb2b3f874b69c9169b3b8427a2d745887dddf97320d8765cbf8d0dd78a3ebfe66ef2a3f3b0f321e1}
\pessHexLine{b61bf3b8688ba4cbe728a5a85ebaa506d60063a103fbc035b054b19d9ac4d265e83455951413ce9abd2b3e0d9da72621b78ce56a38a67df763d9c37b54e296989f7d4c13204bb6c5a4833b3a93205f09b9be4886b779b35864c79be0511437d6b7cb3f4d152372c781c94097e854045863b9558805e12245258a7650c512830d94828b4a8e9fa41d97acb955a3093b8b74e1dc4cee236b2656565f929284f7bb}
\pessHexLine{5a419f677bca1601950ce1811afa691541cf531049285a807b6f0372ea90157581d8dd6591f395d5cfbd69a52d61dfa4f812d3b79b1cf6db93574d858e14e88af8d540620623e9701738dc4ad0efc2c59bc72f6edfb6d434086935884dd9c01a7a77d59cc44b7968496af5dbd750a0ab14e5c7f383efc2bca3ea4636dd5543cb7744efbe126a85ae8b3f5238c4bb893d895533e4efde9d42b38a0f89c8536e62}
\pessHexLine{ca09bac6b80ac7cc094c7745a211f738a12df3f3ce642ea1f3e2bb8f4a486bedf74c4cc52fcde5ca9ce40ba73a6d3ba6a4fe47c6e8dc8c53edac581b7985aeb9c736dbaaea2eaca54a5c0282694c3cc4f41b94c1a68eb4a4866f293490a9bb1b0774c99dfa393489541774f56a4a77d1e002ed637b9dc9552a8c8f1ad25972cb7d5be4481d8077b91f5d7bce98f4c6a1066adb3fc1e29cb37fc1372410bdf3d6}
\pessHexLine{36d23996d985787fddc6da35d26ef8320ce06ced766a87d1fc87446d27c97376977875e849afb5686aa18e2e8e6ddca9714aa53abd8fd0b374dca9aae87f436bcbe3a2fa727e97b7b13cef90fbaa845fa552a481e6463f93581b7ac0fd795768545ed3601ff4bdec724047b98963429ca022f30a033d4685381b2d26a8940ed072d298235612de2127dd7084cff29b14e0c4cfdf7ffed552fc48fc2076ca52b1}
\pessHexLine{86b5b37e3bdfbce1f186336477391ef6b463d8290cbf68087173ddc2f455a23ec9bc080e02cb5eddddcb6aaa27508404efa7c60f66bde3713e7761a8a0f656bddab33e5b0c19ed408cbbd814b1bbae31dbb5f8c4a11ab27fbf32a0034c8970ade5bdcedaadeda5d8161b20e536b08ba9ac2724d6f174febac7ffdd48a2fe4d3330602a9ac82c43a2f3c7674fe8ff00504b0304140000000800000021009d1684}
\pessHexLine{d5e50500007411000050000000757073747265616d2f5175616e74756d416c672f5072696d6974697665732f4d41552f4d756c7469706c69636174696f6e2f416363756d756c6174652f4769646e65792f436172726965722e6c65616ec557cd6edb4610bef329a6e88542253a96db0431ea02b2eb38019c38b153e450b4c18a1c4a0bacb8c4ee52b650f45aa0d75efa027d93be499ea4b33ffc97dda42dd08b}
\pessHexLine{6c923bb3f37d33dfcceec12c3a93e54ef1d5da409c4e60fe68fe18de54195e222b13580801eea306851ad516b324ba46814c63065591a18245c9d235c23c790482a7586804a621439d2abea455bc0043df732e102e5f9c9dbfba394fa24565d652e9e3662f788b6c13cd0ea26823b34a6014f14d2995014621bca95861aacd42ac92d78a6fb8e15bd4c9cbc577c922cbe84916c905cf0adc25d7a865a552d451}
\pessHexLine{7430fb2cfa1ccee4a6146828a634ad3695607635a44c294eb1b32203490079c104a4b2304a0a581238c10b0ae12dc58d775c1b5eacc03b865ba932d055590a8eda21a3d5981aa9a6b094664d3f4ac95b02bee4441bed10e116d58ed832b222a632da887cd0960613b05b18a6566840528465eb94c2c9dc6e6e5164d60a7156f2ad3436526d54953a2c164313badbdb469b4b21e46df4fdc5e1932994ac449518}
\pessHexLine{bc3b9e3f793c9b3f3d9a1e1d3e9d1d1d7df94302a736666e49da60611c3d1af49a298a6bcd35e167a9a9094b5c860ab6414d59c76e626c365e56c2702226756e92454d3986f490a92c52ca4865d8523890766114c9120b78c54cf28cdf61f68e6714d32931a476976c89e29c8c328bcafd83d9293770416e6f4a4c6da26770d3e4a0a53924ac655b4fdbe4e482ada681f9ceeb350a4b15104cb65c2adcc219a3}
\pessHexLine{980991b8c61555022a0d31de19c5e0d8463c81e39308884562ffcfdf217e46e51ecfe147706b26f6ddb846078ebe80a3c9c4e368cab55cefb4dd95cad38a4ce68352ab8a4ab7186da94d7b985c5974d064985312039486cf0192bd9cc77b1808e03cf4b14d522a99edfdb0249ec80620bed76cef979c172f32aa4f6e766173e785fc0cd9c50136476e60d789cdeaa8e68d34834ea3aecdec53a86d7c86f91ec6}
\pessHexLine{153533da8cb2b265a2a2163462f6aa3254dcf05387d79f21762dadd2f4dc9447273afa399c783cb1533669aa5e1a2c13dacf2f8398be537d1cc3036971beeefbeeb3e6dd2487d3fabf79ef7ffbe423e23984a59682025c444cbd238202d81a5d137beb84dc000a9a08bd57d390bbeecbf9a497254d8971a24256c02da76644adc8f65359885d2b8e526a9f7c9b08ea601b069a722f903ac47b6716d74b02a3b6}
\pessHexLine{00935bdb606cbddb275a9ab8a527d0ae3d81e58ea264d4e677d62e21eae879cdb6243649838f8c9bcd6d72be86436bd5bce3fad21aa46b56ac101e759cdbe5f4456e70c53ce0d7351c9231083b4135f56fe5c7e650d34cd12a450219aa5be6b946736a498a1dc056d6ae94ee158a67c393021f7ef9cd65a7d369ffced21794d52e4d2467905705bc87936f6a7e27631fb2c06fb9323b17aff7d366df43a9a948}
\pessHexLine{25cdcfa03f3f8d46f9d79d0268790815d025c3d7f4a0263e8e9a5a57718768efba7637b9b78e42d80d45213281b9716b8826e2c81fc3e8b989e7f9f54dc3d4793f281fcb3f64daa96f2094a1ddcafdb9ea58fb85818c1a639bb5fe482a15e6fc0e96a87986ae94d37ab685f4d6678aceb05dca6c77df70aa8b8c408f86c1478e8181dc06526bdb7f88dd9d0e7dac36b04669f6c1eb6c303e5d31f530f8f01ed0}
\pessHexLine{d69ed57bf4d402b6cf35e6aee24728cfe954ee227530c314f33d946ab1b2e279a08bd610436df4708ee4732fe246320d63ded1bf16ccbe0a18abe7c152f0f2f93462fb9253b9e8aded71e50cf688a4b96dd43d8e463394820ed359572ba353ac2fc95e095eb8e3c92037ffe551e3182e6d74717dd4de9be950ae23018673c29583d90bd505323c344c920d2b7d60f576ee3878edafa6e38477c645734533b772}
\pessHexLine{e6ee67f5fdaeb9a7313068ef93766e86cbd20cef4a56685b75367183e23f6374c1b1bb0d35fe157cf8f58fce3182e03c20f9ba9ec339c01b1f5a9b9a8bd83d8d7234e91f112e391de0dc6d20944f5e89e6c64ab701db78ddd18832196e6cd46d99e29ae0118f326f0fabb58fe680f83f14d2f82ad2aba600cc25df9bee1974fda6b27fa8f5fb58adef5e82c3cbe0b7ed579e150f7954ad518474b1b73f9f7c07}
\pessHexLine{fe0b504b030414000000080000002100f70b295e991200002f5d000058000000757073747265616d2f5175616e74756d416c672f5072696d6974697665732f4d41552f4d756c7469706c69636174696f6e2f416363756d756c6174652f4769646e65792f436f6e74726f6c50757368646f776e2e6c65616ecd1cd96e23c7f19d5fd1411e4259146d720d0756220392bceb1890bdebdd0db280a110c36193ec64}
\pessHexLine{3843cff4e8c8f19e7c455e022401f29e777f8abf24555d7dcec521a53d76815d69a6bbbabaeeaeaa9e8f4f0697d9f63e17abb564c3f8884d3f997ec6be2b17fc8a47db313b4f12a65e162ce705cf6ff8623c78c9131e157cc1ca74c17376be8de23567d3f1272c11314f0bcea2822d7811e7620ea344ca24bc5f8a84b3abaf2f9f7efbeae978705eca759617a7762df69a479bc1c9c783c1265b94091f0cc466}
\pessHexLine{9be5924580c2776594ca72739eacc62f72b11152dcf062fccdf96fc7df9489145b583792224bc7e7715c6eca24927cfc9558a4fc7e7c19e5b9e0790bb4cb0c1ea73c95c5f8691a670bd8de85905fc1fc62fc92175999c7bce887c9f96221140e7ae10bf12c11dbc3e6225a512e0adc512ee47ac3a58807838f4f7e36f839bbcc52996709cb5216db7185217314cb324a581ca5590a5449d8c5e5c525cb96cb82}
\pessHexLine{cbc1e0358c988b93256006136eb2a4c4657174cc930241228c127898f05802f3e639bc5a8fcda2894857302ab91fe038b73c9b2759fcc70267e77c99e59cc1be13be41ca2a9045b4e18cdf01766ccbf34d2915bf460391c649b940a8f34cae5994cf85cca3fc1e7ecdf3ec16311000e2fbaf26bf1cb16d0473c792df9d4e7ff9d9c9f4f327a32793cf4f9e3cf9f47aac769646485240abc465a374c1a4d8e0da}
\pessHexLine{37b0004af012c45566885061500236e03e1351800c282802a47acbe19f54b2cb6f9fbf663cbde149b6b58015992d5b00d3c5fd2f0af686ad506c7059451c4b429f4905871f615872ff2b262413054b33100ef61a18942502c524bb45668c952aa4806201eac57dd9e927f6c4af1765b15e64b72980ca524404083f4f10b918270e06b0ad947d1bc9f13371c717bf130b60c28548810357d19c274a29903b5a3b}
\pessHexLine{4039186ac7ab2d57f278c25e24881e6e38e7206d246840c342e6a55aa360735e8805572a00f4cb4ab0160b46ba05c4c9725840291c832d2ff8120695605daec4124c12bf037160a788e2d180c19f2151f9945d01c7d8d020c386551de206750de3983d39823fec5481a9ce4626dacdaa0938f40cc6aaf5c61bb05076f8789b678b9764339722fd1a4545c87b338f08f3f48ec7a5846da786284a477cf14aeee1}
\pessHexLine{15a90751836426cb3d5258317a67a4b0a6a3991e438f3d044ea171d44aa279962596265bd4ca489322d64605b5fc5ed181df0132b86485204035d05baddfab405a3e3802e95da9cdd3d46599b2193bfb42910254e888e4ed022d1b4d55eb14002ae1f074762bc082da31f42b0da4a7971118052771062e6dba853fc481f334b0ee8a0d5bedda0bb2c1ce7801dd915d04d0b004462fc59d223f18f84de4c19b15}
\pessHexLine{926fdf021f0848013e8303904b43fe977c05f0786e88a8d98548d042de4e7d4a308274a6461bc0e3c9c8fc34c59f2d14c2ddbc992a2e83b8c2647267433372168a7c2b2308d6d1189ea4056d0d4466959fe72b1295ac9460a7515e1c6af44c9382352eda608a42e48d65422767fc9e1656180f9a59602cb086e08d041377276fb3138a0130b2405639c67fa86c3f9ce962a96935412d485b858041b0c41b6562}
\pessHexLine{1dddd8180c9e556d8126d5076110087f1892dfb2efdd1827fa4eb6ae5924f5ae607cb4dd82e7a25fad14e7311c093489d82d0447eca77ffcdb989191b62123152cfdf48fffa099a4f1c6d0fcfa575fb07c993809d54454e12b46678696858a3f959502e1acc7a0d6316c21f6e18b17e226abc4116cb8550f4fd933089a8753f67b5ff0e09fc9c1beb16e726ac23e57e70275c408965538c1eac7c4fa1d50dcb6}
\pessHexLine{db2059500f45e9117172dcb5b08815645b3c4fc46f381c0280d82732ca575c7a81a263304e7d4ec6726f06f7362eadef34cb9b0c89025e35265572f9e813beedf645130ee45dab8539c4711565aa309b0e710c4e5f9a7acb245a8dd82dd04db9f1354fe0f8c46ea2a4e49e1527e6cfe42d9cddd9f0569d005ac948af1b0858dd9ca3959a5237d25d3248ab6891a938bcfe33b59f6567da2819138de6ae0a63a5}
\pessHexLine{febb709094a11eb17ee3aedbec9fe3c04893dfb77df816ed9eb6f59b6d1d2fda1b09c988f9abff0e80cecc11fe865f3bd5ca72b10245414928732b2f743eb7a77266ceef09077c89cfdec1dc978f781e6bb7f5de84a36a591e4740f4ccceb93d567e987882793531494f036105194526226ff87de35cb5a8e7cfc171c3c1f39abc0206172df2fdc24e26c67b68eba0a1eaa583f302591f7d6a70769be55c4694}
\pessHexLine{a512b997e911296e5099a5c2933bcf7d3704988f6ae22bd2e7070e04d3e718d8139f31de80aa9d797844e459060fa91a4747d533d8288ccd475ac03cbc4781dd1f392db78624e7604ab6526cc49f8c9baeda0febc455ca36ca75a2c33a681b2d05f18061a09a54163d5808911f5031b5dcd633c72033265adb3b52ab337948d83f137921e9b9c1d0ac8f9110ab4fd4c36c9cd40afa2a6a85ec535debd40ee2db}
\pessHexLine{54499424270926eb9ad840ba6489d1a8498fc98803d4ad2225014d3dd287e7373b49ab61757c83a9d496325cae4197aa86e7babf2e93bf5706adc9e19b09f0e0c7ffa9d38efa215e47e90a622f9997a08943036ca8a03927a5a400ddbe0979770b95e7a0aab3f5606f48fb129d2aa1767b7464f67be47bb4e62d69b989f23a3a8e7f01116d3680921261ba4405b8982c6959cc0fbf8e2c244c4f2867f78dc365}
\pessHexLine{2651ff665add9a51d29a7a8199b2b046a1329b49d290d9066787deaf00d6c3603ca9e26c6be829bf12383fa7b07a5af141282d048b6ca962cbd3b3033558c15130e05c74664f483ffded5ffae9d47b3ea5379a61e67d38625a99adfe06eff1773ff80fade1b5cde4814a834e8e58f00feaaf8d76d27233e7685f8d8dd619e9372c8be332cf399cc054258e722c2a6f61bde1dd25968fd89fbf8c24b2f1f5fd96}
\pessHexLine{ff95fd39a6fa243c682abbe0d8bf7626d3f47ce503413270a34357b2b8b3852221ef8fc645b9d9bd1955f3eab19ff83dec274e3379c0964c79adc7aee47bd89524f45a36160a57b43075f7448082c21e4d722c067869f5f44642a77ddbc1bb4af852521f40e7d6d4602de63407e225350d4fe1fa053d37bf69a075374def476a35249275cfea0110c79e6614916a42bb279de2774ea7b88d4e7140a778079de2}
\pessHexLine{fde8d4a4097b924abe7352c93652c980547207a9e47ea452956d156eeb02765807f3fdbbcb5b620010b4210485329c3fd35d046fad5c6914b02ded6f35919673fe35de39316e9e28774e94fec4a056a2ba30e009f283df00b5fd8a569647714233c67cb305b3d85ee5f2dd38f232707d33fec32c5bd20205fca2c1a9d529c4c62955efd26f5683f5ee9a68038a2baefa52c27aab96b150a05458eac42aec98a8}
\pessHexLine{1561df9d7c3517da7ac857dbc49df2d536f1f1e4abb3746b808a34451b775651696fa82f8dc3bdc4511786690d534b18ee2b9e21946900674f81ad829a0621713501d85648ae492f162ab067a9a9a0fcae44b84d9c3e6990da3d855dee981688fa31fb947dd421c41d0565a2aba5d8bbaa2c3fb28ae862f26464caca20b1153d2072602a2589f7a371ab5f3af6b21f1e035ac7c36e2c7a533d77d69797eae8e9}
\pessHexLine{d4d1a9d375a04f2eeb87e59b13dda1a3722fa850d4ba48740bcf38b570434d6a54a53d0ae046535a73e267968653d8b619be67d1bbae6d3dd78b0f5bcf677c17dabb2bda0d1adf1375f938a80fe3c3713f0eb27f9f7620d5a7dd20b05809280fc8b0d2ffaa593fa80bc100f67a063107d50f748fce0446892a6c5a35095aefe810545f8233f5486f1555dae1369e50952ddbf055b40fecb811f6b4027d5a85df}
\pessHexLine{0151b6409c56204e7d88ae4f4c599aa65363ce37d90d9aa93cdbc0bad5968eb04b4303784511ef01c648674d068fa0f69f1dac7c55b240882e9c010e7a9ef7a38ed8f0c720cd4377f6346036e6b3698727411b3d2913b71d58da0d11aad4475f0fe97439458338d41bb538fc617bf5bbd1523943bcd3661f37c9af5ff375f6ff81588d139eaee4da43ae152b33f4b8263e3e66813dce927dec6527a60664ceb7}
\pessHexLine{3643727a16861b1e1e4dd60f4321c088ac9007c79921cf9a75b53654cc65c5d6d55947c073f8c92142c4c413d0c63f11c1490916e87849b074f14e47103397b19bb98cd4cc3275c7b04e8612ea9a72d8129c68c7d048c94995b0938751bae2f43a09efb71bb8bd78b4776d80e5c6cbd61bcb63cc4414e75941f76d28054295396b3ca93ad9e95b1eb7c9c05ada56a3d0ab8960e0a8d300c24c38deb94a8f7e82}
\pessHexLine{2a899b0c7a4f32b73aa9b74ae3aa2aec4be0eafc2a755be0ef242df9caaa4f8c56118601fe4d3cdb8ee7aee4d59aee9b5b359a9de5a3523bf0aa06d3cb7ee5dcba17ed5907f68f1d4d2adc3ccff7b4fb61dae059e3bd261ed755a0054725b83a51417ed770ff94ed85b487ecaeb04237533c5728d69d769dfee0aca9f7a4476c6028fed045dd6a4bd4dc9680a187723b401bb15824bc0592dfde4207d268d7aa}
\pessHexLine{bb1a69c228c6c5319aadd60f5f6b9a75f41c55e214451272e1b429fa1951563f5951d8cd8511eb70e2164e77d8d4a093edb1948da61a08f2b0c86adfd8aa4774d5538dcdc6da63ad1e3c3e2060625a12264e24264dd231f1e46412c88c05a46467626568e249531f296a95b8078684acc682517398e8078a4f553fb176a76f4654ebc7d3a98917bd93b74a9296a990ec07ba31cd16655ead60eb9cb90a82de5e}
\pessHexLine{a3078ddbe6d92a8f3634ecbb722ec0cedc67a51cbb70607664ca2dfa262dc76668f871f114eb315ff2ad5c6ba2986f128cd59bb1dee3977a8bec4cdf8dd57ecb9c0045bad0d459e9367405f02f2c1509d60ac81bfc45c93fb5c460d71913e032bff074c1dbca88fd16680cf4b914795c0ad984f2ace03f8c008861a832c36b1e81b321f28d35c09d74e9a2482faa4c2c29dc6e766f00449310a4ba987a76ed6c}
\pessHexLine{a86ae954d43277d71c70dca6ee2bd0760e696b2657726c61830fc6eae9bd7fd799da3130bc9c67d8a7a16e4b6341c7b66ba82594806f7371a3a6f8dd3f099f6989788b6d4d611decefff6c16459dc355de179e7538015b2432edb15d5d6db50507352adbcf5e604d3d07fed005a91397041db1225374d5a626c19b672774f941b1002fcde2171bd89bfafd29534278609d65cf8c26962a03d2a6997cb5c19e81}
\pessHexLine{53f6e37fed78451edd04e972d29aae7baed9c60140a5e57295076fc4e015477e53978e41b7ee9414f1bd8b56ae4d73b8a3063af3ff1e8d27da8944f13ae870d4df4bf1c522b54e06b51079ed751c54bef8519700edff606ff8be512006aecbba8f501c98e6ae249b5aa65f0092ad20de874c35f6768258cd3e48b19a1ac17a5dff1a8c3ae063224065fe7ff3f295f90288ba1d85abe1973f52b4fc782353df70}
\pessHexLine{051758132a6492b6dd3365fcf7b9846742905dfcf76fa5197b0dcc6db9956682640a1795b7bc509899953582be0411eaf0c80203a28cd779f13ce55f8a5c1222e1461598e60da41c4dbd4e8c7bd86366c32b149aeb3257da0535d705694c851a2e6760b743a8f82e5d7df0242a827dd500fb40cd617a8953822fa55c6107a3fa508ae9b6f117ca96cfd24e25b0d88731878dcc2ba470428f5ffe89160b8c10f0}
\pessHexLine{bf5c7fbdc2d1df8ab8ff55246333951d8d810a108527d96d41d5aee6cf23d94e79a54eadd6530bf9815ef440837980b08718f8bff9370dba3c8367796a61dacc48c1b0cd0ccc82c2ddaba66f4d297b26e6f80d227de5b2e3ce82cc1437fd44a405a5113ed800f5edae086ec776f1c44cab191fbadad741cee6fbae9721220d76282c00df664605f457c6e041e3e7bec26f3d113cb4fb0a1a2805299055085b10}
\pessHexLine{be040776d140ed4a197c78a06da6046c7fba06b713f5eda8b240b11245fbe7d2b0c5c97cdced4f3ccf4e485482db4ec12dd15dbb8698e3a32a7d2a56aaf9eaa44a0a200abaefede4073c6f0605fb968bc78f14d5b7b70479f13b1a8c615b15f54875c0f9478d9132de706c9ae1cebcfbfff6567f8d18ee68ade311d7668cc1ae62d21bb21b30b7b128d14c90c7af49dced5752f0e9d83f2757e73411150981fe}
\pessHexLine{5013f5795563499105f6fdbb260fa460769b56db5d7117f54e577fe547f57cad9286d17ad5b634782d0ad7949ca9670dce392c49db584b7f8447f5a8b6788eaae7dd2df42a7319a27d5d3fda3bb90ebfd74886497f30087053c662a43fb908bcfb0359ecbc4c31e145d73a6e854c79d17c17b38b538faf02f17e2a800c6e32a56d4c7675983659dca72653adc874c374d599b036d30b93ee3a4d87f65712d475}
\pessHexLine{6235889649b1b98faa94496272469415cae6fc9eaae7be2bd416d6c8a2274fb53a60e580574f18f491adfe727560f5d40564d828da59436889939b8f84b56377488d77fba9b4b93d06b650c3a1bfb877e7ca9dd3aa25e8ee7aea0b9317efaaa88e5552fa322b30659e2fbc0c77d339b109becd6f2bb25b70330477ed5db7af9d79fb7e07d50050acb4271a87a423a2bf9c096b207ea7ffe068fc691bdd823bfc}
\pessHexLine{b43b7dcd276ef13c3542eae8163f958ba1aad16db9ceb372b5f6da62fc4647ffce5f55f5d5fa782e6e7422ef58d9e3f7a9e4a68505af3bd71b5bda7099d66cc40e93d95ac5d5c61cf8a2fe79f05794ff0f504b0304140000000800000021002985ab69760200004705000052000000757073747265616d2f5175616e74756d416c672f5072696d6974697665732f4d41552f4d756c7469706c69636174696f6e}
\pessHexLine{2f416363756d756c6174652f4769646e65792f5265676973746572732e6c65616e9594cd6e1a3110c7effb1453f5b2a8c109a0a40d520e10912a52922a29690e552b197b582cedda2b7b3604457d8e3e505facb3de85204ad49603b0f3e199ff6fc67bd84dce5db9f2265b10a4aa03fda3fe09dc561aaf50960246790ed119c06340ff885a247798a30ca8a1b21a3d8c4aa916087d7104b9516803820ca03128}
\pessHexLine{6f661c652c10fbe72647b8ba3c9fdc7c9e886454d1c2f930dcd48229ca22e91e2649e17495639298a2749e40720bb795b45415a33c13e78ecd162d05313656fad5959c613eb1ca6963b35792eec9e4e24692b8304fa81f8ca685b8aecb482f1e9cd762a45455f02371ddc3ee9be42d4c97aebb6417144d1cc87588711694b3e4a5a22499b2b4caaa85b4196b0daef20a213021c5cce426dbcde701897f220b92}
\pessHexLine{3e43123076b480ba4a485884b319908b018ea1b3ba9ce195158192de1b46fdf5cb78727a7c00a7c7bdde51ef83207c1a0e0683eee0e4fd3711e1595960e081e0b6fcebd1bdb8ae7232250f280ad8122c3e1a6d71c5a98e21165c4ecef25a82aa036b1c5d986eb7d46a8c70a4dd03c87901dc8b9ccd3c3ec21d662610fa00e9b2060f43e0497460780617bc1a691fbe437474e0d7cf5d5353be9e798e84308b13}
\pessHexLine{076ca7bdc6b9698d96aec1191bd0387f09dd290e7b9607d2975edb8e866709ec0b15a5771ad27d9eb9b1979af7d3d06a2d02f8f3afb11bdeaf2f95057ce2ddfbcb6eb5009a2cd49f2aaa37e9790bc30f48d75e36d4e45bd5693cb90aadf5651ef00e7a9d560f5f8140bc62eba036473cf21c62189f4ebc5fecff13ebaea901dd2488de01186ebcf95f9fc77b1e686c6823261661b136b6b273b15b2cf5bd6e45}
\pessHexLine{afe56c5a6eceee03e6fcb26a1f183d5a1dbffefbeefc06504b0304140000000800000021006179b5504d070000ac19000053000000757073747265616d2f5175616e74756d416c672f5072696d6974697665732f4d41552f4d756c7469706c69636174696f6e2f416363756d756c6174652f4769646e65792f536d616c6c53746167652e6c65616edd58dd6e1bc715bedfa738456fc8865c5b52e2c42ad48256}
\pessHexLine{654380fc2be70708dcc57077480eba3bbb9e9995c804bd6f9f223701923c41eef3287e927cf3b33fa4689a35d442a80cd1d4cecc9933dff9ce77ceecbd71745a562b25e60b4383744887f70f1fd0cb3ae3179c55314df29cdca026c53557573c8ba3573ce74cf38c6a997145938aa50b4e87f17dca45caa5e6c434655ca74a4c314b4832189f899cd3c5f9e9d9b3cbb3389ad466512a7ddcee45af392ba2f1bd}
\pessHexLine{282acaacce791489a22a952106175ed64c9aba98e4f3f885128530e28aebf8e9e4cbf8699d1b51615f664429e3499ad6459d33c3e32722937c15bfe273a10d577a3f7b932c13ce52587e59607efc0406df67e0b4c463c9a5d1f1994ccb0c083d12c6adc09834aacc733c7386a2e8def80fd11fc9fd31be169959106b5cc6aea40d9b734dd702e8d486a6a552e535309c0aa3a3e80c4063bea9594edf50a9e8f4}
\pessHexLine{d9f3d754ce1cbedada24071e537838d31c06785a1630c8c25445af3152e622d208626aace9955b5e22cc42c2b02e6b9572bb634caf31000355ce0d27735d8eaf4b9551ca9412087c8ad3312175244b62013718c09c7fd8e5f4ed578fce1e7e36a2879f1d1cdc3ff822367c797c7474343e7af0f99fe9c9c1e723aa58c5957f7ef0707c74f4e99bd8514032380d5af13ed0fb841b4b4b693dae0d9b826f1a67c4}
\pessHexLine{c428ba624ab827df73792554290b448c8ee9b96269ce9f226c79cc8bcaace27309b6548a1bb7c53fa3a8acb8a467ccc48fc592675fbba0854823d08e1b97154f6d6cc70e310451660c40755052ad11058b732e8cc9f998cb4c3039368054280bb2bc0247ed990800647c161663071a78a21c5b2786346823774c8f915b6e7048c711e1a7f38b068f104eb5ba60539ebbc742cee39990e7194e2eccaa5d788295}
\pessHexLine{1f986bed7927065fc35d2409d440c7fe2c67ee28f63935ae0d3b30989fcbd7d0109af81244ce3df7da13ad818399d629ca404ce360c97951309abb485f36f02473be274483e0817f3838a4bf879106bd4187b9b7d79e27b69b84e527e14b7cc57270571b3bbf99691f025264152ca60b26e77cdbf4351881c8399474b92fb843b7c90925d8425dd3b7db6c259bcbdff8904cbc7a3835004b1b3980486ba36a97}
\pessHexLine{2c9a4ab92e099b99df71d46acea5d52ca77737c2e024e93880f9eedf3fd2e1fb82e3f177ea55eb1b11a24fe800511a204d6c7299664298eff0f0537c202f20f934d892a434e081de5de82dff07db753fa8e97327a6fe8881189dd8c2ddc6ad615cb0ca9f24f5caefccece0953714d2e56cc9d3da0aad4d1b1fa75e6668336aeb0292834d1130cca2b4ad31e3393ca4dc26f19608bd50e55cb1e2cec4e84b290c}
\pessHexLine{d2fb54a8b406305078f0cd2c0a0bb3059ee7e415d9cdc6c62f6b90fb82ad00409c32e83caa407e23a071f8cf94a174f80057fef49e18db2d25c3fe86834d6ef703dfc27383014d247d64165cd932a3798131916aa4599aa3e1d1a8ec3016424753c5245a28ed3292a310401699b292d305734dfb5ad712c5592ebebb43a9b71e56b45f8d7f1b716aa27a93a0fb014dbd3adeda0ab39fd7060dc0aec58d42b3aa}
\pessHexLine{420d5acb564b911eac1f48dd6807353708753b12338cf175ae2e0db74a23acdfb6e1303c14832dd57144fb6e9da053aede584bb3bc2be16655590572c76b9bbeb5028e02d1550b5b29f42850dd069c35d87dc755b98bccc2b65e33dbf6adb33954e7ad998e3a78487f6a78feaf9f3e4e2df40a272fceb325cc5902c4ca55ee416bbaa3cc825da116831cf06e0f979a656d37d064d58da96e12baf539c337872e}
\pessHexLine{bdfbe167bbd3e83dc7493ab713281e7cd68ecb733551f3fe39ac91e1bb1f7ee9622a99bdf310aac61c9dbcc235014173b1e4b80ed9a4b12dc2bda63df0e527dce4505718fa707222bd2b9e9032694e4b6dee8c3a7db4dcc4dd594e02c55e71af0d2fca328fcb99853b8c609f8f2c1fb68100abec5e413b9a0ea557c07ab826f65fa839ae6e841eb5d7ceb577c0266171596dc2dff50efd151f0c699296353ea7}
\pessHexLine{f8ccf6096db4a6ce1b4df9eed0b6ddd4ff2abcc82e34bad6ef876deefa64dc56253cdc77b24c1c78414872de48e2de5520e7720ed33b37e8a404370dae700edf7dda066bc1bc94685ce381046ede3944a3b22f3bd00219dd74b781857db23a66ed22a0b393f0b79e89faff867e2caf815f76664ff53787d560564ba4f7c95fb0432b3ab7c6f086dbb667b86173b42137379c4b6ab479a3eda29458fb6f3a7e34}
\pessHexLine{05250d9dbe7b1522d1b5a06ee2b2ffd62685230f9a0666ab0a18a4c5d21520df129b85e2bcb9aaea5decf08cf2ca74b7b8b1562d1ccbdd5ceede16c46fc35de5fdb720b813bb0c8b3d6e4e4b865dc1b98dc246f77b1dd4ed399ccaf2963db5b17bf05ff1d57892ddbebb476dc6655a1415aa304af1b6ccdb681c46d4f498b62fef2dede7de325464c8a2ae37b2d7a2bf3eecced69f120ebd61c4f58fe84712fc}
\pessHexLine{8ee8712d7d7360dfae428567de4cbf2626cbf6f5ac30abd1fa987563c77070a13fc3dd43f84ca05d411f3c5db9c38fe8af89fdb5cd2cd16fbf86dabc77695b86ae65576dfb28c30ee63d6c475c66eee33f7eb5fd3b504b03041400000008000000210067e2ebdd210900008622000055000000757073747265616d2f5175616e74756d416c672f5072696d6974697665732f4d41552f4d756c7469706c696361}
\pessHexLine{74696f6e2f416363756d756c6174652f4769646e65792f536f757263654c61796f75742e6c65616ed559cd8edcc611bef3292ac8c1c36887d26e801c64af80d56295c8908cb557860f8632e8217b663a21d94c37b9b313e466c0406eb9e5e86bf204b9276fa2274955ff90cd21394b41ce21302c69c8aeeaeaaaafaabe6a3e5d46d7b23a28b1ddd5b04863b87876f11bf8bac9f81bceaa04aef21ccc4b0d8a6b}
\pessHexLine{aeee799644dff09c33cd3368ca8c2bb8aa58bae370913c835ca4bcd41c98868ceb548935ae1225d4f87e23720e6f5e5fdf7c75779344574dbd934a3f6ff782779c15d1f2691415326b721e45a2a8a4aa81a1095f37acac9be22adf26b74a14a216f75c276fafbe4dde36792d2adc97d54296c9559a364593b39a27bf1559c90fc9352b6589aff3bb9a6df9cfa4f41bbe15bae64a4fe8fbb61679f24a94b7729f}
\pessHexLine{7c2714bfe5aa686aa32d8a9e2e7f11fd125e4aa5e41eeabd04fe80ca44b9052d1b9572580b74f7462a60a0d1d5698d4e344e610ae466a3791d45efd0a3a93f1a683a1b4885e1d060a405cf334d71b01aa43ac368351434b7492a71b928f150fa2cdae46c7b0635535b5e9fc18ee7155709dcb2f48f645621d1312686f60dac395ac7cd132b03b524830b7a14a5b2a8725e73bfd31e374224a14da5689f2ef7e8}
\pessHexLine{16d07b0c3cca9450e52c759b788b81d511fd56fc4f0dd7f598e909901fd64c0bbdccd99ae7806bc53dcb7989eb589941b53b68725154e04e1e93b88d44946a56701380aa0b8f460f1b2b24c21ef7c8cd023a824e0c3a4b14d288781ec67b0e68505496e41bdc699dd331538b0759e1f9bf623502e68167df89acde11489626f9dc916d3ccf50a8628a912f64991fc8edfca1a2b390c9a24448a2c9f8626dd085}
\pessHexLine{cb82302780f6b3f55af17bb8336a6f9942ac2cf843ad183c271b62787e89d09439fce7efb04004c3e2027e0f66456c9ef997f4771c4751a5d0df18d68c6fa06242d1f31b0a022aec2f860f7ffd015a958b737802e7316d18012c8c485229995dcb72ab082ceff6d23ed587a2183c88133409c3b52019bbe1a220ebcf635894f61fb1f5e397d295a030176ad960d51a4d07b0e940f0718047790f249b65c69774}
\pessHexLine{642bfe86b0e78ce87bb3e769fbaaef06fbec09fcba75c5a3bec04563cbdc03c53739ace27e309cb78c240c7de6e2ebfc660313f765e084a7fd191653a2288c877066a6f4d795dae2b3a6843de1ddba0b2e5f00f9c43c42ddeb03c8826f59ec0349c98ead27ebd7cab01cb5b523486910e47996d69430e11aac130d3791cc795130d89a3cbdeb22ba6a97f6a3bac07a8b901f092ec6d04667800babc008c609ee}
\pessHexLine{9c20d2ea97687d8b808b182eed82e49cbcba3ea02a9562a7d5f6313a065df5e1a77ff8aee06bba47ac45eb879ffe8982e98e95d813e6072df261eae75dbb970b66a0cf6fde4ffb45688bc1c289d33ae5a87bc7eeb1bf9061ed0e2b27b4caf9a6fe44f3e39e27e6596e553ec33853ba9ec7ff275e7dcc133dc967d865618722264360e7ab2ae69e439e67205f7cfe02d42677a978e71a514802364a1a0600c70c}
\pessHexLine{c0b11182af6c6aeb44ca61561e8224a472da529a574664b4a49af3b5b4aea56241755d0c8b2e36a1d19a1bc37ec715479db57c85e5c865f625d657978a672edd938bdebfcdafee07fe87cafa4f0c624479dfd7ebd406cace7baacfbd72bf95577ade6e437a292756a8dc560a24e965ade4a9e2d0677758243ea7705289217e3faa6a4ea9f18a5b856da5eee8a9723102a465d2546f61682acf37c871370df29c}
\pessHexLine{35f65e751892b82132a67bede3c0e820d0aabbf126d9fa9db8e6338f95cceac4bee9ced336abb74f90a1b0df8eb67883f98e1e8df4e9536d3ec89bc93e3f8f5e2c46548deb9a4d3bc65446bdc67edd43d0ca60914f75f6291879988dc13168f1d8dba621e6766e4bc2c737fa412e536b1a966bfb8844829f8ed2ba726ed3f52d4e78b672b739dbf22c4f8170d6e8d8136e908bbacef9929799606540c73a6aec}
\pessHexLine{2483e177e06dafccb6d83e19367eb61827156e1c19f06597053449b6bdbab7ca6f82d9736f8f4b83ad3d8cb59a98be7729abaafc4007b70396eb66024f5a8ba23fbd061cf3e8d038c6d1c43856a5669cf96409eb9e8580b7e56ab47b3ad075c9352c2e136cf5686878694af44b1ab6137b742be18fd48fb44b064f3af070fd1a1650fa94a671d322cb8ca96c49d336f60c9611593822efc19d87db7448e0c310}
\pessHexLine{4c53f8e93038063fb3122c4642de3fbc67fde73de6d5c2121f8e10ff8e0f877eb76df236f0fe8a26a039113839979c804e6b7d3c9e5fadad2e99d0e21383d4fced5abd7fe6c8469e8f6f4e39ed1cd852e0d6851d5d0f3265498aa83f842266b19935a912efe17bb3e97bcf8dddf93ac43ceeee895a74d9ab46366dc312b632e5c70e3c2b58796bba3e801a497285ffb7e6f9537e52827e3a3ce213f07635c481}
\pessHexLine{7c306e38ecd89270635e292eca8c3f984a6c6fe4cc755dca9412bceb46ae66b8bafcd44d229e677665992e486fe98eb1e065fd9a347f7c5d9ecf1e8fae78fca21e727b4473924ec47678fbcb0b3f983d5a6de27671348f0886b9dc2fa443a74db1a69fab988ec5e938b1e611abb805dd84fffd49e696ef8ea961467ef8f16fa758e5fb16e1fdcb2e3bde5cbe808f08cadc266374c7ddb4f108a45ca5317fba13}
\pessHexLine{1e71415c2a72725b7b09ea926e63eec55db9afa416544f704add898df98c115c09d80f4b74915776a35c85f4eb7746277d1bf1513194aabd36a5eb40931a6263df7c111478f3c5809e929b73cd47173de995fd56846affb1d8e569b1eea591321bf7eebd9bf27f77a4cbe34513a60e5d7101bf9a70c11287b091a3d8dcb78759cd389181dae0ecae638c3e25716a82568dcba7a6dcc83c1b2aeaffc485bac299}
\pessHexLine{632536da0c2fb65df70ad66d4f6225ca3fd037967b3e7a51f0aa29cd0798e475b76ccce82ef1edbdc846284ded0d333b0bd8c167b4accbf671b7c446408ba26276bef87ed4dbefa1d126f13eb329798d1388ffc863baa0cdc865e53ed0d1fce20693b10b708d7b75df2f448695556cb089ea89f618067c4e775c4ce03ce423b81e27c5a36fa1b388c929289dea57272130a7db8fe063c44fc7d6da7e3ee4ec37}
\pessHexLine{630ee8ec0babfce9412aa17914168f20dec2ed51ffa8901fcfeee661bc17a2d40829fc395e76c63bfb88eba6ca567f20222c18cb26417142455b6b06a565bcb8b4eb87c6e3bbf561e56e54fce473d2a8d61e14fdf7bf4ece77e35831b1f2ed7d4ee2ac5a5e1d8e37b8373198b9bbe20c6ee28bd348f045eebd51e948bc8d4914a1b4f9e3a3bf8cff17504b030414000000080000002100347d597e02060000e3}
\pessHexLine{1300004e000000757073747265616d2f5175616e74756d416c672f5072696d6974697665732f4d41552f4d756c7469706c69636174696f6e2f416363756d756c6174652f4769646e65792f53746167652e6c65616ecd58cb6e1b3714ddcf57dca21b0995c7a90b64e1360554d7090238891327c8a248056ae66a4494339c901cd96ad16dd1757f20cbb65fd07d3fc55fd24372462fcb969d2e1c1b16ec21799f}
\pessHexLine{e71cdef1fe5e72a4ebb991c5d4512febd3c1838387f4b2c9f984459dd250290a8b960c5b3633ced3e4152b1696736aaa9c0d0d6b914d990ed207a464c69565129672b6999163ec921539ac4fa4623a797a74fcfcec384d868d9b6a630f17bee8358b32d9db4f9252e78de2249165ad8d2381105e36a2724d3954457a6a64299d9cb14d9f0ddfa4cf1ae5640dbfc2495da5c32c6bca4609c7e91399573c4fcf9c}
\pessHexLine{28383d5522e3922b9724fb7b9f259fd3902cb2c81ce20bfe84213d99587654fbad39e918b546f6b2128adcb9a6736d729b24aff15c64aec1d34c57ce68a570a09633edf6264ad69da5b136469fdb70d4eac6648cfd30017b8e6d92cbc9840d62a289d12549d438c6a40d892a47c15d632aebc328892fe051cd537a8a6d7ce13396f020acb489df5c4fe7164550317c9f29ac4d85e19045f4beb7307f2eb150b3}
\pessHexLine{291b17eae6fd257ee394151ed358e9ec27323aaea6f45c538198495a741309e78d2fd1780ee378b4703958d871c214a84053e7fe58a6676c10363ee7a4c498152270d3101a5b27c64adaa9474a0e23d2cd91a0038ebceb80884a946c81325e05c26dba8fa3baca745937de09ea80f4b1314966c2c8f0e417ae66d2e8ca874f87f4c2884cf1339db34ab9acdd3c7d5a3936357a115cfc9a24bae68a9e0b973e96}
\pessHexLine{179cbf9539123986939cf3efd09227f07e567396248acb52501102396bc1f6d62368a41b8788a887348d805758eb536f01c8437a0cceb4ab5fd057fd7e42f8ea05a036b65b3fa01f5737e1e3cb3ecc00922869c8266c6b4fa53380236c89c6b0079d39a423811279e4bce2425a17fae46df6e9306cb4ab911fbf6fe42cae2ff9d3cb3a132f625e5d9c8b4882af3e3d0a069726dbedeb445c3dd7dbedbc357df8}
\pessHexLine{086884f9a69a68956f78c073734e3f6ceb44c788777e4f0651b3d162c4e7e587bf5a820f60b981e40d68a2443168f13d68f972f9e16f9c8fc7db03f4cdd7df929928af377b04c5d49937cb904aa824ca8c6e48a4699a80c8c825001448a78c8d931389ec5a3a7a82af73b7f4e20c6ae43c69052be89c079fbd2f5cb58039018aa8d7d100963c376455ac39f61dc3ee257462e471c7260efa29d20d882df871a3}
\pessHexLine{d442cc37c0d04f4329bca958f6e32038adf4a2a040860c1719ead8e9172fda11ec6fd3fd3daffb68af31924d28fb2ab54f37ca3f0289ea4f83db4b4aaf3aec888d3063afae0068836357fad172e4ce7c6ee36ab9ea39b9e97a406b0d5e3634967573393c0b51c45e1cadc1291cf1cccea6a22a78b794c5eaed94b3de6e5deaa7765e96ad3a41f96804dbe10ea7de0d37c28ec2c7f8eeea3dc55265db5e790815}
\pessHexLine{66688a252677b5addf1ebda56b51d76a3ef2018cc2af5d189192c338376102c208b7aa80b6639ebfae15bb150a4602efb733851273546b9bfa9d1a5d1851deb3febda924229d1f499335980730aa2011372d3d24d3d24f1614478bae232f9bb1742731ab05f6aed1cdf4dccf1b68a96e27a1a8a375cc3cd279bbbd51bf75fb117c6fd534c037d3d338b45a2eb1263370365c96638d0f61e0db60b842df250a21}
\pessHexLine{85923f7ba90da3b0ff458657093fd9e255e2062d1d190e67ed27d5cef4d532aa6dfde97aba05953b45756512edccdc9aa211065dc93c0e4681e867fe2e1a85efde4dd7d54e04c48056430c98f0af428bf1dff75580d271ca69298ea11f2ba8b06ffc82d27cc15913061f08c96d2ed560e6beb17077e6c4c925d620d26f3906df69f85937d15da116efc8d04d906dcb4dea51e00f8ff0e32fce2ae86ceaf57504}
\pessHexLine{e5bcf6aa8db57eb74afaf8beb8e873ddfe2fc0ae8f4a6dc76b8df1d78facf17d8f51c546f8eae48d69df276fa47d947b7bbf2394b056165598a1623ce971e8402f7ddf0aeff5c2dea7cbdffe88515fc5cd6de5200d5d38d250f447cb0b7801997533379dbefcfdcfffa14ae9a27d21ffefb9f62a1f8bf371715d6bae0375d8eca7026df0d7bfff5c83f2d6d380367d0f56afc3d1a2108336da1b05e6dd477adc}
\pessHexLine{b825b664d9b9bf125b5cdd1556c2551e3eeefc2f90ff00504b030414000000080000002100dc41bbe6ec0b00001439000058000000757073747265616d2f5175616e74756d416c672f5072696d6974697665732f4d41552f4d756c7469706c69636174696f6e2f416363756d756c6174652f4769646e65792f53746167652f506c6163656d656e742e6c65616ed55b5173dbb8117ee7af40a70f951299897c33}
\pessHexLine{7d704e9971324e9a19e7ce77ce350f1d570389908c96221512b4a2def4b57fe35edbfe81bef7a7e49774810548000429caf6b5d76426b14960b1bbf8bec52e003e3b895ee7db7dc1d7b7828c966372fafcf4b7e4bb2a61978c6e63729ea644bd2c49c14a56dcb1248ebe6729a3254b489525ac20e75bbabc65e4347e4e52be6459c9082d49c2ca65c117d08a6744c0fb154f19b97cf7fae29beb8b383aafc46d}
\pessHexLine{5e9467f558e403a39be8e459146df2a44a5914f1cd362f04a1a0c27715cd44b5394fd7f155c1375cf03b56c6efcf7f88df57a9e05b18970a9e67f1f972596daa940a16bfe549c6f6f1755e154b7649f779253a44becee171c63251c617d9324fc0c6575cbc052165fc9117ec2aa54bb681f7f7e8ffa64ad3ba7fac9e7548f941f0347ec3b3ab7c07dd335aec5fd19297f1f976cbb2248a9e9dfc2afa35b9badd}
\pessHexLine{97606c4ab64628c957cabf8bbc28f21d4b4e161c641b3f80534829e81afcf93ebf63aaa528284f79b626b72cddc2048a5c3d2e95a74e76799190b25aadf8e7897c9e1168b3a904b31a4525406029f222261fe443b60133f892ac8bbcda4ac9344b08bb63c59e64544e165983e5a402686c0bb6e4d07d2fc59520896e18d98197c9866e4b92235872001df82025629713a951192b6c64d0ba04bc31db73437000}
\pessHexLine{5d73989bcdb61274914a9597b26114e5e05d62f93b8ab605bf93daa66cb3a1806335a373f6a902757e4cd94a7ce489b8455ae08f67e41b2afe1a11f833dac927253c6a5aceacb6636c255f421b986e323a257f6c1a8fc764846cb4de5adde1754a172c3523c477a0951e40feace5af78511a118d6c3202b373981a7c618925a36d5e72e9112958f5d692b187124dce50f882af2fb284d3ece253c5ef2cf971b9}
\pessHexLine{df6cd4ef2882cc548776176b64ec83261bed6664b1879eb71480534818c96063d48207ae6ae681e94648090c032401c6fe0076ca97736874a3dee51bb6a691d3c6556e2e159a439f8a4d08fa7a526b71d3c023612b0966a0c9a56c4446ec33100bb1203d2d64a333f29a02f02463bf676b5e0a904254c3b13dc1baef53720a137c26bd26f55ed25206e53c5b17e7c51a26b5cac80e11f592c86e3b3d778b3d9a}
\pessHexLine{0522a720a496361d83972cd1387ddb224f701a46887ba5bf8a5c40dd7891e769cc541c23ca88783ad1d368f5c437a7f08e0c13722a1b8f41078f5f4be39fb7327600d194e7efe14d346e54cb33bae8068e3663449041a765973da3a882ea603c10f4c1e9b17e80bfe00907b4cb5b9a4190461b8e93a4e43cd50a4a584cc913a7c914d96b3719d518f96a8c40794246c74c646bd091429e2f766ca9326df731ad}
\pessHexLine{3b3a43efdaef43b16a4fedfd3cf9001f36dadec399ad715d87b59c76cca4e1186337ee6df3dd9c26c984c81f20819101b280fe3e45a5381de3909c67e4153c329c5bf1ecc32e579cc0608e8d66877533d2ea383855e14f330252cc5237f9fac54b52ac525f314c461e2770943a4f94ba2a7aa39c269ebce12c4d4afb9d0e25d307449323634667c868cd414f886882445fb769a893e2e974dc83d136ad310874}
\pessHexLine{0de53bef2184fd3f605fb18374c3d06942423fde1c4b529588d0e59f5972a573389f041ceab4cf86679d0ba4ce26900faa29332dac48a7db6196f2e5a7bfcb917fa7ea08592a6994ab01a5cd139392a95c8e67254f241bebf7e46bf0ea135bbe95c6a11fa876c45ae5f1358faf655133ff5441b5335fe655266ea0bc90baa26c5e5e0a25045942fad50435dc606efda6a454d92a4f134f0ae69a507488395f95}
\pessHexLine{2a48a934eccb4ffff02315ce0f280aa50c4006aac0a3031512fd1e53e927df7dd38ae9b845a4705b44b7458d8784cf89bbd0ea341543a90b6b6bd6c69db5c521aff8160e4b188976bc0667ca844efe3fca72191e77847add56d0620dff413bc756fd56d7e1ce4228db1e150cb5ac055be50070a591b70e495527f663d46aa2c7578e9722e84a486d3c094161bae7441b6824201aded958b54a9c70a27886130a}
\pessHexLine{21a51d3d74fc5800cf95b33d8ed72cb709ed54429d0926152855cba9f96b4f9b6b876bc8d48b16b61d7df0ed35afb763dbea43e3f445b71e07289d7026afe5260d28e66c86e8e0b2376a0c73f88ccc5fe028e3a32a3603ec5147c168c7142518096b23516690da2c9cd8dfcb9ea50e9383a3dda3c63a27fb51c4f3f632b47351612b55b15d6b329f474862c95cc992794a20bbc62d94961f83f0b0a1d10dbf36}
\pessHexLine{1c06ccc1e3af3618f21c54f42e3e76604077488f35de9858c4914e5bece758cf60f0bca285f0d2a03aaa40eb7fff0b171833b40e3d56e00167bb81b2918be475e87bd508b2f930ab7799ce932450ce36e3cfb491ceac5b526d77cc6aa238d22de123fbc5b41ec64dfde8760b599f6c093dad74d078590d36f112df8997a1d97e99d403dd78106f7abb86613bf6992e0578c7db25940be25c6d751e581b0d580c}
\pessHexLine{763b8c1fc7e09fac24dde358f9864e18fcce4d881a2264d4930934a24dba0498ac41acddd403e2400a7d00d45fb5404d4e6cc8cbc5d25e9d8e813824dc0e064f0762308cc240b631732def30a1496ccd26f440463946b4f20f9ba60755b72acb637864a5fa5c3008f073dcb1b7e9a55f289835089910b3058f06f834f4dd31949635314350d7e799c3886961dd63518fec813cb24ba47b135fabd9267d5dc900}
\pessHexLine{b7148c525aba949c7551d2038b9b7f5a0cb2d3cd609a7d20aff7f3cb00f6fb096c79b08fcafe73b9cc3cd731c6de553cc40dea9d1b19d09adfffc28a7c224bf6982689facdec3b48df0fa7b46756e73219b2f73e761db96c4a636eeecbc8c75a2ac92017f8ac2564186d359dfa44fd0c01e0004edbc6f49ae3460657900a0e81d3ca2b759aaf8ec96b70feb8b3ceb1c19ea6093cc33d5bd94d99a04f1d43fb51}
\pessHexLine{28e5a969117e5cef1c820b5896a80b16d678f6d8ed8d803a05096e25aa019c805887b485da4ab9080d392f70873034b01e27f24317c8575bb93d52f34a2815c372eb33dbb14b9e666723b48be84fa0b3a1e84ca23eea1d3291a69caa37a99a6da823a63abcd5e835f3f6deec6880774c70ffcc561b75ab3798eccdc14e38b75cdeb35b18d2d0d1cc57c0db09ac1169ae5c840019ce7dcd46ba57ca29414e1557}
\pessHexLine{df86d1d2bdca0de574566b9bfc4e5d9f38c25f1d451c0ee4a06a78f186f8ee630cf60a49af0b3665cba476c84d6365c1a834d29f5f6bcff720c86c6c054d9cf58ad72c0aa6e3c36e9ba073ae2c2de70b2e0697a107acf3ead0a089261995de1c5e54baf123543a0e453f144ceab9aaf6d4bc3abbbd2fdc0ab08f1c7aa16d73a317a481cace0488514bc9716b59b83fdf1eaef311cbe920ab1e7b7d6bbcd449e4}
\pessHexLine{0115dd308c7794743d927b21ec6451ea3665d7492bde8b64497b77c33958ed3fa2225ffef6cfc307b0bb5ba68e2045fea6ca9a4509d8841a9afba1d67967addd2fe87cd64dd350c875cb009da3759961a7699a0e4738e1e0e9af157478f6a7df582ee0992872bdf4ebdb8bf242ab8566cd5532ea340d44cacba8772d059bab7fbafa54b2db57e84c87dee3e56e60eafb2f072fcafca2ce9e1b8b6409e6eef41b}
\pessHexLine{5371cbdf5ad55dea86e0f03f3b568e4209ad3ba1e6ceb51dde5d1bc60fbfcad43a9fee3f85af37af02171c2cc9ba750bb8f67ccccbaa3044383eaa5699bacf1d5f5b42faa67becde3296c43277b90f45e7d9a18b312638c875ee6054b463961f6a6743e2923eaa86153adfd0ad1c7ed5ac0783969bd9cbc8cef41b67e8b479006da27a0531de3f6be6e45d13e01a2507045025f14e9fd1ce887b11fa38039b60}
\pessHexLine{3ff603743f4ce2c6a29109e5a8d23832dad77975be1014d4914bb02e1ae558b07048f5a137076635289fe72b2bf67be38426a2b963f1f37a06fd6259e11aae36269e9d9c906f334696ac107cc50108cd072982cb33a2e07721fa5313902f4f88f5be95fc58c40437f5294819939367519d6c39dfd01c1f1bf43739afb8883d495dcee920789d72d5e6c8bb1a07d7a17a6958c8ef4bf41d202b09c01d61b78f69}
\pessHexLine{3dd7ab854f1873b7a8067128bb50828d84967c5ca6066a6fd652bf246c9037f4a2d890115595839531163ccd4abed5df3fbd33f9eec13c0f3aeddc34ebbf94bea964cd8cbee3e2965b69fa90a06a926425c05a1d6bab032b67078c02c524daae3e70c1f17049694298baa92cb79274006be8e2a716632baaa1c4aef50f37351015137208b47655184c7243099f3626521fcdc13f477f29f61f504b0304140000}
\pessHexLine{000800000021004a68d63fa4040000730e00004f000000757073747265616d2f5175616e74756d416c672f5072696d6974697665732f4d41552f4d756c7469706c69636174696f6e2f416363756d756c6174652f4769646e65792f5374616765732e6c65616ecd57dd6e233514be9fa738889b141af7671112918a14a2b2aad4edcfb62b90564be4cc9c249666ec607bd266815b04b73c0312373c058fb24fc2}
\pessHexLine{677b3269fa43b7ab7645556594d8e7effb3e1f9fd9ea6603335b5835997aeae41bb4bbbdfb259dd6051fb29c09ea9725c54547961ddb3917227bc9254bc705d5ba604bfd99cca74cbb629b4a95b3764cd251c12eb76a845d4a93c7fa58954c870783fda3b37d91f56b3f35d6f5da5874ceb2caba5b595699a22e39cb543533d693440aa7b5d4beaefae5449c585529afe6ecc48bfe2bf1a22ebd9a21aef4ca68}
\pessHexLine{d1cff3baaa4be9593c5785e68538abe0e0cccb093f96c3e82bdbea7e927d4ac71ac5e6be96251ecd4e98910b9b487ae239db055d185bd0852afc34cbbe0b0f472658ea82fc85a11a90012265a95096734fb9d1de9ab2047adf6f0d8e8ecfc98cc78e3dcdac9958593991ed47c7a5b41350105d07372efae34be5bcd21372a6b639c31de22b8d225ca026b061d9d75673918d8cb5e6028146ca3b41313b7acbd6}
\pessHexLine{d0145bb559fac072cc37fc128a13740e374e568c70802043e06eac5369cf762cf35893e5b1b12103a49b22e7a69a95ecb949ba3095545a44e635bcb959b0bcc2cffb900253a383e3dacb1164e600223666d95c5a157ff989f55c59a32bd69e7a746c655ef20b537029b89af985380859cf004b0cf14b20b84b67503ae890800b0cab90787090381e2d52099b7840cc35d89145116067152a0710c827722f08e5}
\pessHexLine{153c4ed09d241291462761d0a323e937e8ddaf7f50c7c590e0a347dfe2e4c40d712923fc75e2e1a85db3dad9a51f1a1c3fa79d8de4222e34fbc41c7987a5d603d12badbcb48b81b2790d5281b1b148b87a1ef0ac0224943069f623ea690dfa0fe502458a5c026b3051528781792c3865299a87370d7d70f0336d6fd2b2a64d1ae29ff6be0e390a2e55b5ddaec5bd3b57f736256c86d300dcc01b0c5d7b9c9728}
\pessHexLine{ee50074c149cab82375af3a5756b1cfdef7e80ffdd07f8e74b6f25f07e766f9c590999176b8192f1dd01a222411e0e5495ce5c683d4189661c4fd6b211956537692275a175d94629e27b256912cf4ecc611804aedeb27b2a5176dae27bb70b74e56e5d9fe2e532b3eb72435a57e16b4abe0bbe8d46cd57fa40f34b5bdd71edc381fd4f178face726858689567b2b3a1e55ddf7467b12adaf453d59e97e15f6bd}
\pessHexLine{949f2ebc46d27a2ac37db57ea1a08d4d70cb9574f32aba43f5abab6a5df4bda4eb5bfb1bed01a6cf1ab9bdfbedafec837aa45b38cfd54171097787b8ad85951a85755ad748622fbb85ab55cacd3c11b039c02036637c00705d576c636ccc1ef83e3218d3d21d85f90cc658895dae69122344c6fce6d6efa8fd60fb4d30bd0e4d78a4dcd47889c2ef7f021370a1e92be212d3cc1728a38fcb30769c66708ab44a}
\pessHexLine{7b1c27992bfe9b3a6eb213f31fe6d8e487b18aff41737a58cf11b18481714112d06300ea3abca9fc8fd6596e82fa515acccdb04f73af8e96534b3e4d07eae117edadac0d1bb7f6825e776e6b65694cbeb79751675cebc42c642576de347ea772ce348de33c44f8cfdf6dc5cde1eaed8579d3543c918d85c3bd2ef11a512ee8f5354d6d12cef9907f1ca6f7bae4f60dde0fd087daa12e15315876aabb684a89dc}
\pessHexLine{6cc9e836f1e3c1a3fabf504b030414000000080000002100de1f744111050000930f000030000000757073747265616d2f5175616e74756d416c672f5072696d6974697665732f5146542f4c6f776572696e672e6c65616ecd564d6f1b3710bdefaf98a61709b0e8c0871e04a8802bd88d01d77662b597a21028ee4862cb253724d78a9ae6bf77f8b1ab952cc74edb00356040bbcb19cecc7b6f664e47c5d4d4}
\pessHexLine{5b2b576b0f033184b3d767dfc1dba6c46be4358373a5207e7460d1a17dc09215ef5021775842a34bb4705e73b1463863af414981da217007253a61e5824e490d9ebe2fa542b8be9a5edcdc5fb0e2bcf16b63ddb8bb0b66c8ab62745a1495291b854551370bf207b2aa8df5748e6bdf54e76ac5eeacaca4970fe8d8dbcb19bb378d1558e4739c22fe8767a7865e6bd4deb11fb9c79f4c898a5d928544fb743453}
\pessHexLine{6391fd40f5603f6be9b9dd4ea5158df4ec1d2ea5c68afc3d79df57b0e44afec9bd349addf090f7b31e42aaec4e71112f6453ae8d9682ab9715c9d10bedad510acbbb75f0778f151d96c2bdd4c1fd86d745713afaa6f8167e412b979248a3cc867eea159825e8980864246015ac8ae2e201ed160cb1536aaec008d1588b5a20c840d63a645482d1505b14d2a1da82241a7706f57aeb629e1b49d466300b1c6d28}
\pessHexLine{d68a7b2b3f042f75cbf9137006b85d486fa9d8e07c08e1042809ae572a160e36d2af0b57a3a08fc4ec13e0ba8495328b78170faab0b8731934b241a518dce3fb861c483a174c4ae97e3792a0afb9a5d2a10291c0a56b6d237c6373869e13494a586ca3bc56a8a96082deb7dc0153a34d5488bad2bc42475ac53e1af967aeedcc72ed96c656ec3ad7bf20360842acf17c41fa75941e390c708de0566328852eb9}
\pessHexLine{2d4755500bbce125afe891c20844441763735175e0cd1fa8013f70e1d59601c5944555e212d6d9b2c7601818cb85222763b88dbfa22487302e80fe0ea87f11fcf6ad293d02dbafabc8f0145f7618ed010639ed78c0c915112d5497b5b10c9968d5b01388e25bd3f8d6c3b2d13087c9f7d077950a6f6ccf136cd66891ac5a30c713601517d64c833e5eb5075f45c70396393fd835a2f3baa65a253cbbb08e2639}
\pessHexLine{a05c022ddf364458881fdedcd6c3e1907c2772cff17d0860b18db7c9206022f383b446c7ae13deda0dfc7a50e22ede7972737288418abafd9a6b743c85a0e2def3bc4b69de56efb714c65225b6057d46ee506f0899537749ca4b68539f409a432dd7a44e6a09571d302d9abf84668344d8f11eb6b3f0eeab5330defcafe9e773ac93043c552765145b15c05f3b7e0617c714b80b960e8bfd4e0fb1f705cb78eb}
\pessHexLine{e11cb08fdd248be4cc51d7ef6cc30838669090a77d8320f398004ee86f0c05ed4dbfbdec26c049db66c30009f2dab5e5433224c6be840d1f8569a8a98e81e6eaa758ff8f090b18b70df53a3dc7839f60c077f4a6334765b0875be24772fa1f300c9ea04a2fac8e2a992407b7e5269e16897ed43d17a95f3dd2548778ffb20e20969899e0bd31f9347021d0b930dd624b2a9b30c1a9716a082348aa0067003c1d}
\pessHexLine{1f2d2dd22cbb9c65021c42db6b01eecb46c9d5ceb297532bd9c79031ac6abffd2c166dfba7c4d0d66178275a4ca0c3a517577278b577968cf35020a3c7b4dd2995b609da51f6c837814bae4893a8649500eb5f76bbc3459b79bc7a9edccd7b5bd571243386d3880f2639d29ed16a925a4657ca907b12ac0d1b8ff304eec1fad09b418fbb362d242f13e733c24c05c8018e0fb07f1addcfe9f205324c02cb4c4d}
\pessHexLine{4b1a0cf6289acfe78a46a543d7ca73434b78d2860618d7dfec3bec8de9455bf776655cf37a4f1834322b9e8a99c7f4ffa0a6c9ba073eb9c841b17d11b4e51f243ab491a78b872c67d4f734696b9ebf3da3b227fa6080abad57cef238787b6b5481ba0cff5fb470ff0d504b030414000000080000002100b5dc642a0d0600005a1400003a000000757073747265616d2f5175616e74756d416c672f5072696d69}
\pessHexLine{74697665732f5146542f4c6f776572696e672f5265736f75726365732e6c65616ec558cb6edb4614ddeb2b6ed1452844660217e842ad0328ae5d1470623b715741408cc82b695a728699195a561e40575d17fd81005db55fd07d3fc55fd23b0f3e444baeeca6a864c3d2f0beefb98ff1a3bdc1a12c578acf1706a27408fb8ff7bf84f32ac31364650c933c07f75083428dea12b378f00273641a33a844860a26}
\pessHexLine{254b1708fbf163c8798a4223300d19ea54f129517101869ecf788e70f2dde1d1f39747f160529985547adce8820b64c560efd16050c8acca713028ab29c9035e945219a263c254c5249fc7678a17dcf04bd4f1f9f1457c2297a8b8980f0225239bef4d7d2815c64fc9bbf87bc10d53ab43aed28a9bf805ceb8c00285fda865a552d47797c172fe96192e45fc9c599bee2ae12c67a933e21f1927692a2b61c8d3}
\pessHexLine{c6de3329f3ad7c742c48ae8ebf6586427528855132cf313b5b5871f45d1b55a5d6f6fbca78890511f354ef2ae0e5929535ed336616399fc6df30c3e267556eb846133fe5221b0c1eed7d069fc3d1154b8d85a973167435d5869bca5a0c33a91c0889a262391c130927e8e6010c60712758819ab08c5d9bc2c7c070a198d024ab686124a448c9eecab029e15ba38f1099b40717a4102fc91f584a95015e615a19}
\pessHexLine{2a88e90a904a0682a1bc8d6c6c0d09b8cf7046ce9475c28fac200d91542ccd51c3184edda76732c37c08e301d0abce74eca8218adf78f36b876d58e3c272408c45695643b8fef957c7da325b987458290a5271b3283accc1882171be87784e0f205eb08c158cfc3c78b2262ad614a61c0d65210aa4fee4bc9a72b326225d070c49da605a579eb7667c00bb5aeb5f9bec802fe06143f069f4357a522149c17ed7}
\pessHexLine{554dd0de21529ef30bcfe9e5ba86a835b77023014216cc1098da534f9ce68cbea62c3f2d51b9967357c6f30ad56a47a69290ca829a8c135eb5fd749b7f1b39021a0a1a2f9572b0df51da468ea12fc3890096656e04404151ffa1a2be30e3b610911a00b039b325e86bb229d24ee9b9f2ed97265e958cc65ff6b4cae66876accb5e69dd5a950fef5f96b05ca0b29931f2b812505a4e02adfd1b4fa9634274b3b1}
\pessHexLine{748a848294bc45251f58a6a6d5da93c471278186a2fa00127a77c9e83050d9b7cfc0a9c0bad9f97ee883a7c93ee0a43b74e5db429e6351b05ed0930e023687df8530f23ac7f7e88e75fe7ac9ae95455bf0e8140ee100b68639c48102375d91064df504afd6b58cb6a0fdb58fe90b2c91d9f10eb21f5de51e6937f0fa317da0db09e9f0b0738c93c2a6b824426e56ff5dc0a3353563a03de9df6401bae22825a1}
\pessHexLine{a8d6945cfff4dbce992264fb51bd2e624995e87a97ad12dba9d02d237525b992794f2b499aaef3f1453be4d2051373dce2653bbb6ef5f621dc2518ce2cfb524b78152a7ab4150023b276e47c48842649af03b377d5d63d2d4285affa52f14b3bc03ca484db753bdb2f51eaed3df39ddb5c7dee3f3825ef72b692953d0afbd889ffee083f40c44aeb941f2663b0b072a2e249e7fc26e6bcd01a5dd10d2b1b0874}
\pessHexLine{c40fe334ace22ea287d68f83261077c26798f11de1b40051897232046deb0990b3c9d996139b0395d2aeb466a483235c7ffc9d7e8cfc1129750dbaaf3ffe41292ee862468ae6f46dd0202fea5d361ccfc4f84e4eef2897b4166c0a9053d28466d88d8dc3987561b3f0a4211dd1d0fb057a547276c27520a2e53bc504dfb42cd67befbc33a0adc2ee2eaa66b93beb2f97cc86f046f5ade5ca6b87c861a67f9b09}
\pessHexLine{ceb620b1f282ebced406179f7c7ffd3f37d8ba5d6c8ec9faf724c4c8674cd70dc32275d56e0c7865e2a254e121b7127cbbba2533be43f8a69610c8b63fec987c93c837bc0de76dd3db1cd13ed5a6a71e3db5d36ec44b418ebfb2c7818602a647d039103c1fd15efa26e1b31961bde1a6da3674a6e1ebaf9e802c70cefc4409d7080bf2e6cea9e9220bf652ca291150e39412e25b3599e0aec2f54eec7a8bdbb0}
\pessHexLine{e5ccad63613d20e639aa9b0b82bb34b745f809db78503cee7581adeb42bf833bcb9a82f4d2d69bd196161dd69496b2eebd1eaabda6a4dcbf82ba11e85ce175a778366bb375fcd79f616c6e198dedd4274a5f124b9e515367c5945b5c77bafda01dc2c72ca72ac49c17107572119fa669a5140af251c8c4c52ef12a12d93c5a9b44ed31dda25064f6f74eff17f91b504b03041400000008000000210085ba1008}
\pessHexLine{7a1400007b48000033000000757073747265616d2f5175616e74756d416c672f5072696d6974697665732f5146542f4d617468656d61746963732e6c65616eed3c5b6f1b577aeff32b4e910793324959c222e82a56b6aeb1de15ea7512c7691f0c6938e41c92230d67a8b948962f801b1481fdd62dda3e142852a001ba05fa9e147df30f88ff837e49bfcbb9ce0c29f9b2451f36d835c99973f9eeb7f31d6d0f}
\pessHexLine{83bbf9eaa248e68b4af4a67db17b6bf753f1551dcbfb325a8dc49d3415f4b214852c657126e351f050a6322a652cea2c9685b8b38aa60b297647b7449a4c65564a11952296e5b44826302ac94405ef67492ac5fd83bbbf7ef0f5af47c19dba5ae445b967f6128f64b40c86db41b0cce33a9541b0aa27b09e4896abbca8605c9455f5f24e3a1fddcd0b39fa4b8060f49ba892a36fb2a48a8a8b400d8c00e4f71f}
\pessHexLine{0c8f339955e5e8af6455ae19f54d95a43434954ff490df45d5224d26a33b59945e944939fa7a25a74994deabb36995e459397a0474ccb37c29ab22992244c9b439f96192cd1f2d645e5c8c1ee679557e3143702fcc5ec1f6f0cf824fc4bdbc2e1220fc3282a59ee0c742c23fc9b40c02982e72d8290138c42a2f932a3993c3d50208d0983710097035cb8b6594264f230452441932152904db0651218179b15c}
\pessHexLine{49f827ab443e23466611ae29d2289bd7d15c8a1a45a1ca9151a95ce2401c55155156ce60f5910f53398dd2a8103072095212a5652eca7a4564202887b2ac92a506471193e4228b96b20459930e2f822007e8c40385858cff5a4eabbc80c1793605aad5553401b12b25318108283ef9e41381e4457c10d90b81ab6f0f87e2cb225912c1c478f7281b0fab8528dc817b62fcf67598897d218f9eedbe7d996cc3b0}
\pessHexLine{17e3e071fc373bbf1c88d3699657b21c55f2c9decea7bfbc75380aeee5c57954c443430d5126f34c4cf3ec0c088538f6c63771a5f100585189f1e5ab7fa09ffd1142a554209633f1f6b5e865624f5cfedd3ff5e9e35bb1b71f08a16463249fac44eff2bbdff776c5967828a374b44ac4b6809f38f85ffbe248647d78a5c71ff403c0781de47bb05ff8c041f4c10b261113e008d63d82e5f6c5ce788fd84d7402}
\pessHexLine{fe09f9249a022b6591e431939130217e0b90fe7914aef2f3509e86a0681e4a8021afcca0c2da80a1985c0092c5b978fcf6f5405c7ef7f72ec2218862b8acd381f790970e93d9ec10a7ca59021b5d7eff879d81f85578f9fd7fc2c3555d2ec2695456f07d1101bf17b0bf472a71f9fadfc42d040096ca67e11ccc23c20d2a25aaf39c3eb33e4c9f25328dc312845f11e8f2e53f238de043910749535a614b13d0}
\pessHexLine{063689f8404c93629a4a22d25f3cc6750e15b1503543a298cf795c5fe8f51b24428c99039a22b40a92259fa15420b9c203112a6079f96c2ce4690dbac8861ac594947a72a14dd38d528c93d2e807aa0f2ecabc5d15c919d856e1f21898809bc6c9990b3c402798cffbbee0a2d082f06ab975c4146498a51a99c2ebf40dd2482e20667a41b87f867a352fc4ce6796c19f81fbcae64d6c13b03c627585b6b7e4b6}
\pessHexLine{41008f2b07cd778865df08b3cba52681da3ceba0b459a9074c51761d60ec5b93f6c0b3e4daa47d75ef51c3c6cf22b49060ca76b62f5ffd0be931189fb9cc648183805a62dcb4a7a3243bfbfab4a876c74db3a45e3ce8304e6c8e88a5250c113ddf16f5fb977ffb3f6ffe3b68487d09ce27ec5c15df889e794526c2fef248ac1f0fcc7297dfbeb456821e02f4f60908ceb1d290c3a021d07ab1102cc15359e41e}
\pessHexLine{500e00da62000cf0d48cbefddceca25450bd192d5705bc259d3054d22f6fd0db2e93e35a872e3ad17a601d2c646c2a36708218b186807a9f816f510a586c6041675b350bc1ed6672eeeca59f84fd4316c8afc1d014605bda8299b0f929206e5a153984096202415229a6e0403174f05592762c4fdf8104476217c97035f21e6907c44ce0c3c06554c874f474115dc82dbdf4e5eb1f1abef7b029e946aed02497}
\pessHexLine{329db55070846bcbfda154eb1db8888e13b72146ba5ed47a05073f0d90c232250f98767a40cdd687725a17251a539fa92a66d4a1a78d0a2d270d1dca7a3a651a3c88aa160de0c54db1e328fdae4f946ec45bdf760702b1c0bd060dd503b4db2cbd65598923352ffd1802f754e405cd38533479a4e32240186259310627735a4fc0e7db7050097d495aa1a96526c18f20934f2a08b68bf91af2b13b417c805d2e}
\pessHexLine{f954c8484463d927cfdb8ca936c45588a672a91d086b321e7644410fa3a4444f82d8787eb697e6e73701a322ea5b8f0b348757f4742c2e7029a24ae0cd848966c6003d34d2013c3fd2499ec9e20213931a7c1838534ee25a448ae298824f16df736638ac2b686b33cf1740a4228eb9c9a3fa3a44e5395b661648268da71938e1c859f0fa34ff0066007a5dbc40315c44e9ec3c42d13e0731526236ee653777fa}
\pessHexLine{5a26b58a1247402c97495643d89ac96e59c30d71d596c27a526783f9e1b5a3798528b0b4f25eaf1215bcd6245aef2292bee16d60c1b90a0b438656b24a562952e20ab4f4cf2d674e3b6d51723668e53e03a42dfe56d602b25939292288ab0ab4a585cca6b2693e398fe7b20b3e4f6504ae713e04fe6d575192062540e1cafde9acfa82f78d9222741606e00bd41a08f31fc144b08e902bd337c69a70eee57505}
\pessHexLine{8f7f0bbbf000fab627ee2599d8f5c279a086b7dc965d1008a4f402164c66c25913690568643e712d2832056c77ae58e0f2d57f38c0992541def474472fcd2e7645ca3d3ce06f3a5b8cce220f0304c1c07753705ab26501a0f136de87dc13e553962ed4b73ffbdc7961a6c2f0373fba290d901904bfc24c768034c7b559723042c448917ecc2071936194c558d19121fd1c2880d1e2e1e001797f187e482f5030}
\pessHexLine{51fb3cdfc10aa9e495c7597b23388f7a3f1015309d806ac00606d6770391d3776b692d639b7c454d6d33cf8a07fe87733648f24d67a810be11f06669fe6b4c5cc3e410935f1ae83934013a0cd6db288f93ef252fc0004d7b644355d486436db65c9719f687f2421f243c0893151482f0fd00ea7058fe0286e02df0af2f585a02ae12aede55d2253a16f8f822c788a90a9d45abd33abe27d80da837c1ed93e863}
\pessHexLine{02d16f91a45ce4e7efa0ec1f849787d647e1fdc6dd208446060fcc8c77b4242d4ba404646095c2549a3075cfe1755441e88d852637acea2a925088e09447bca04f8dd71549aaf2a82a3bd55131ab1defa13539aee7aa5240c121d5f0f2040f26ae534ea5a24fbb9cca5525aed6edab2fed4cba5d39427bf1f0eefde44462710c633a841096b655db4c27c77735ec10b646264d31b178e4c7de19ccad3030a8ca}
\pessHexLine{ae54c6e281fc445c9cbcc5291e58c49c4ca4afb34010a461cf9bf843df2f53d23e58f7707664b49fa24800167721f0e6f2083eb9a1903dc82a09b9ead02c4e792ea049c8e1f10f91615ae465893e3f41960239280b2937e66c4f3b923615a4bbb81c641b93b79e93be995c99e6bc5b32c77694b0dadb9c252aaae37b6b9250362395cbac4f4f2da23b8a2f4f8d83f3f94090f83c60112b9b5904818c876f243a}
\pessHexLine{693205b5c17a9e4a2f0a54b2161f9eaacc057596463889df7ae2bbb26748daaafc9bb2bf1395bb6b72e165bb518531dff7f48afef9d695f926988e2b126b737470474cd3bca4c3ec4a1610a7204d2d75a356f61c89799a4ff0bc139487149f881b54c952d25ba94e82c5aac8e7852c4b366cb17c02bbcc8a7c49419babf7f5323c0023eeb3a35c24b34ac6c0926c2ec5b34c9c2771b560c6bce0246e56c8d31a}
\pessHexLine{92be0bcd1d145400b55ead28c9c56c8e66c19b05bfda13fc89a52f1a668aaaaf7ecf40c2b75738b394d508a012ce920337a4204bd3a32918de594d335079aac6c369b1b5c3ad942034f96c0630b8e030297a040b2d02fe520c8559b43ff0030ede53add3b5a196a3691a019bc080e1f7289d3279ff1824b134f96014cd860e556f0a83ad6ffe3a90a6d080cf50d5e6288893045cddac56122b42b1ffb9b018b9}
\pessHexLine{90885f85e67f6a39c802408dc0e7f3e4057d1880d9ac4ef23a8b4b8442edba9424fe23c81e1a13fc8c428f25121d9a41a435cdfd5339abc482fee50e9885fa90a70d7070cc7d560d08123a40c201fdd14e631a2db7711e8d702746ab1560a252a3cde02b262ef8b3b1353fbc5f35484864a19d3b6701c76a89934487b4dcd6c6c5118d267002885a29c63aa605e75c7eff87f6a203b3279fcc7b02073368253c}
\pessHexLine{b8b787f7860a68d77d921e3a5081492f2173a47610fb14a64d17a43d1616b4726dc8bcd8db47b17b1943276335f1f18665362ee2e810440f2d903a0562833ed1b38d9248235c49649fb86b330ac7333681089db8f2ffabf9d6498ec61d0fb9eaa51619a377dac431fac54c73d0d3b9d0571f5d4d78aa92a5cb6f5f8a9e9f0ff1a1519bae4daada98e34bf83a4d56513ab41e9c7d3619473e55c242625299d86e}
\pessHexLine{48f187135270f795eaa9921899747474b921482ab339e82b7682a9b3a93829a785ac64a003799d6b0d39d70221ce8b98816a1dd0d6cae4b8610b523ea512f4d24490cd20857deb62a569008f775db68e20eebd332949d7385b5633dc85ec774a3e9d93e14da2b7ec709eebc50b4f960188c056933934558e5585ae7ef1a8d742430db4c28a56f4e79fd473525917b1ee8038f06b3b5fe6259d5fde6ec5cdfb42}
\pessHexLine{1fe4e27127312aab977d119a15a24979cfeea7a07fde86e1b9d85f8f8da3795a41807c2314f6103618d02ff882712ccf6415d100597cb414303102a77cb376eff6a9ad030eb5db84cb3c26cd7336305b828c57d1978ef43dfff9a7e7b4e80ed07db7811a22112767039f700381cff31951da32c5965b600a2802d63fd16034476490286323e6c200c5283a7cbd06e51ba8f690e63c18c1a22e13ab33fd06fe66}
\pessHexLine{27c2fe8371e62e27c49ade5a74ec400300580ec3e9de35d5f55a0aeb161cafbdee35525695b69a8d99115b568baf4e54aff442eb7d906d2c6b25ea6e399b33f73d37cf5e4f2a93cdafb1378dea7627e68eef6d7aba9802f7c73fffd47d286260a75fca539bb4ebfa36fc5aac7b3fc6f9b67f8709b445cad2e74a27ffd77085c819aaf1f081b63af60e0fc0163820354d90514913707d3467d3cd8df7d371cf7c}
\pessHexLine{d3a99f3987178f4d2fad9d35b00db6d620e823f1aba21b71bec84b084088239574ab58e52aa296b2a80a963918bef1db97dbbf18538b320208cff1f41c5e609955053d5c9cc1f0669a17b0c52acff0781ddbc7238896ca345f490ea8ca0aa229ea75a70ef6698ea5788e9624b75256dcc633c42e67371ebb6e803427aac01b70104a2eae1330d104c56157c87bbda523dabd4e57ded2efbe23ddc2692aff858e}
\pessHexLine{a4fc45b9930a52be9e3774dbffed2efad123b1ffa3f0c96b12f37de61d6640e0d36cabc1003611184e38a471f4b1a18d9e2e5ee9605908fee449ffe4493778d2c985ea3f594cd05cee6d600c6eef51799f2ae5aa02730dbfc6f13d1e53a0e0e27efafe076d7e1834ca78ec4178864b736c92ac646135b3a53cbe5aea79dcf27e5f3aecba9ead52017fb382a0e27642c0c2a489cf4aa837c04cd7193452b69c07}
\pessHexLine{71264cddb5b45ca82ee28189e73449754f436e669060ca7b04b9ef5a7ca4856b585ce04df8d4b0e7c051c752ed303ddd54c24a14071fee065b0d0ab5d0a36366dd1b1e52b9d5cf3bd54a9490383150e880051ba8d36a111ac9be9ee8e1514ba88e6f48de5453bbba7aa18135273221051021b7b9a3ea84547b0aa9c0d172caa0aeac9d3fff045ef90e7ef32408cd3ec0ded78375f6e3e0ec53a3efb2d5f52904}
\pessHexLine{bb7fc6ca47c8187ba85e6bf60778a2672eab1d09ea8a1b0b4833e9a60b18e87f17f178ed099fba3ce59c92f7627542ec1feca9febbeffed18944cd0d10184cfb701cdcebbe4193f5478d5dc3f82c16b13e364feb25a055548b7c9ef30d803537d6fefc90afa1cdea341daad616c3d0003de0183c54f82cbd8d37f60081a367e99b1fe3176371166549b9003b788e5d838a3e3ff8f44139f369d4687178a608a4}
\pessHexLine{4edc16f8f3cd7f6d228b7ba096aa4ab96a961d3895545545a5795b386b9f2fa53907d0e4de619d97ad755ac76a1dabe9068118fd901ab02ff06427c5331d27df477d82407ba9ce9d5b27d087fe7d2ced6754c5955c709d25d42961f496364a70230f8ee4d0963ce48ebd1a18531d6f4743b8c08940eb5eaf5b8033588d4adbb6acf1002f69b85b75dd366cd473157eee3cc32933c8f4d33448a478e01fd577b7}
\pessHexLine{023fa55e60de9c6c1692499e120d2003c3cb4cf584ee65a8863e3260a6c57b2a8b2a81642b0638c066c4511561e1588a53be2ddbbe83817d33e36cac3a2fd6dc62dd3d1c89034891d4656348798a0b31ee1d0fc4491f2fd20563ef960a9a9ca367c76f7e3c79011af48dbe4b2c66790a56b4e493ed698762afd9fed343d5ca83ed00102a08e7eed957f71e7da1db90dc961e75c7dbbefb8a10e48e30951c9cce}
\pessHexLine{aadf31467be2b7493a01e2ad1d2f040f1d818145b9eb1d8b135fd5407e3e37c7041e3558f58e49b1b6c4091d60c0c80688b0b282c6c2d5736451ed8fc7357c3dfbe237455eaf50ca6f681f560900cb097ac0815c6118548f90ddf2582090f6770a787a81e9da5b477ef0becee2f47a27ee83a1268c6a3ff20b12ea8836681df22a6250571245f9030bf2c0b24abfa371a08a377cb4dbad4ddecd43b70a826aad}
\pessHexLine{ffcfeaddbabae59fedec3893f5ed31d16d4fb01b4309c771e374ebca092c4deeca72de31fd7ae7513b9bcea39a7208582bea6a72c3b2f4a415cb931cfa3db75d0770361d3946dd3a0683ccc28c2dc3f5048bf4c7272e592bca21f8ec7e966a5c58f46f5d25f79b44f478b388ee637c4c575cbd129fe3315568aa4d35a2c92df8c40ddbe1ee93e9d6a091aca2a3504ff00624394f7a525dac243f9a2599c5292b}
\pessHexLine{7127a049bbb5b3cd550e79513649a8a36c2a5312121623252274cf4ffdea07cea9bba2beea96383ef1c97f65f473851d6864136c0816101836ceb491cd1b5752d192c3763cfd50e11b45f293324c2b8a39717d3e1dc187c8beb4e26b8f78f3f1789494f72bd038fce8077e9a8322dbd3fdeb49768c7f6ce2cc2de5627cdf3887c10d142014a2202e27eab09f0d417f545e2c976ef77277140a71506ca5ecb0cf}
\pessHexLine{1101ebe590dd353afb3ae50b6ef4c73a16e03de60bae74eab081da7a41ac3046f0da6795c7e550d8f1b9212feea4091d7e91a35cd75367e8a7fcabdbeb1c250a02166cd663a42e49724770d9c06624283032efa8d7a20cda17aae86f729c2ff00fd4acf8cfdce8bb8b65b46cdc68f52faeae21079768d792a3d7f308a2fb8d37042e7d26daa6186368b54a959f8c2ee06f47ad54d3093708fbac3911c7a835a1}
\pessHexLine{0a435be8b9eed47798834663b2db5519c82ca67fdcbfdcf2bf504b030414000000080000002100f8f73beb590800006c2100003e000000757073747265616d2f5175616e74756d416c672f5072696d6974697665732f5146542f4d617468656d61746963732f426974526576657273652e6c65616ed559cd6e23c711becf539491834964c85deb908360199036ebc080d659ef2af04150b8cd9926a7cd610fd5}
\pessHexLine{dd4349460e3e19f6d52fe01c02247e02dffd287a925475f7ccf4fc905a464a1c0b58ee70babafeebabeee2b349f4a2d8dc29b1cc0c8c92311c3d3ffa037c51a6fc9cb3cd144ef31ceca206c535575b9e4ea3373ce74cf3144a997205a71b96641c8ea6cf211709979a03d390729d2831472a21c1e0fa42e41cce3f7bf1f2f3b72fa7d16969b242e9e35a165c70b68e26cfa2685da465cea36853ce911f88f5a6}
\pessHexLine{5006e99834e5fa345f4e5f2bb116466cb99e7ef1e9c5f41543f66b6644a2234fcc50edc76c7851e06bc9a5d1d33f3183dbdedea037ced99ce73b76fcc5887cfaa990af8b9be999306ff8962bcd1f667f2624537796f34b9914a990cb8725745c43f6e4623efd23336cfa3933a4c08d68a457ebc885cf15c3e5e59f375c318301208e51f46cf241f43b787bb75e73a390b1467335309962d4c9109643b180b9d5}
\pessHexLine{1572525647d10506b5c0e4c0b7b85c1aae263742718cf79629817ac34615e8738c3e33360512b43be78683e6d7259709ee5f44ba23d549c46dfc962526bfb33bb5584ab11009719d0bf41b5c64423b5500c9442123fc2e3021371c3f900c15a69dfc962725ad03e61511a3514b8c29ee4a8a521a74f8d4a69d646bae319579e0747c5b48d2ba346c9e93de4e143a6c02e77c61c05aec45bd23f1b7ef4c068d4d}
\pessHexLine{a8eca4f6211938051496f2055c2f0c6595e53292700c18b9318c2c0ffc8671a1d7cfe0683cf65f91e82402b8fff15f9668ba65790cb999158b99ffe4e056843e47a6940aa9d8e2eb99e6f902f71f8def7ffcc969ffc696fca3d5776c0ed55fc2043ec27f811df33b5c02c8d8964326903230c5ae146bbe6456fd9cafd72cf4df4cf2997a3f452cabd0f5d2c981fbefffdeb6a95a404dac6e421a554016553aa2}
\pessHexLine{d6b4961472a94ed592e490250145df0a8d150985c4a4be0c74885b82af00ab85b847de6617af33a6859e84095fc56d219436f0ce66f33be8945318af06972cdebc567c216e039739e78c2ca3eaddfdb73f807b71fffd3fc0bad1beb35e3d82bf821c77bf2397bfc1f31866b1afcf934fdc835d70cc7e0f1fc590d9e786ca8a0740848081e091333175fc9ef95d93106e5be550cb6c3410e271fdb615e0b1df0f}
\pessHexLine{7679d847d2ab3daac48e9dd263179bd30582dfc3b1882d8945ca9a840a50634a00c7261a6991124a4ac35cd314aa82c31474512a0427423f0b62f4fe0ed6224db1ec1df06aecc849c6e412bb34c5bd2e9441ab660d508f2a035dd45d1e64d5ab4efcd18f2e62c761d4ebf4b9ffee1ba78e2ffad87eb3a5f171c5eadb1fa2f775b9d7c2b99bb84cb11fd39e3a6cc8e54b94709aa6e84a3d45077d66b387c4da1d}
\pessHexLine{70e2b687bb6ba5307dbffbe72ecd09a71aeb6b3b7e33fa0feb1e0624b0f07f6d544ddb37ee81bde30094d3d281a1d3e84698ccc2ccd71cc1ba86142c296d145216cabff9e5670fe8d661197dd6fa38d47decce0e5d4e4894d92e5593ab85c3445d26893740648dd6c5dce200f5fbccf5099159e8a28757b6f011fe6c93c902687a1c8cd236ab2bd20d806840e53a6e43d642d5806e8310268a527bd2c310d6f3}
\pessHexLine{710d55526a5be5a85b77e5b74f026d3daafdb7c6c354dd3376a933aa1bd5b895ee41def6ba8e55cd890f8d76613e3c9bd40d5c5a9dafea57f3bb59c2e8709ce584cc5d64ade9902ded0eb5a303223a30d0d18994fc2ab00837da7337b894ab92d7b449fc59885fb77cf1c0b9a8436dcf4297b9cb6b0a551c06323c05357f617d3da12abb0f9d6d65952fbe96b6bd43db2e75515927885ffbd011b0fb52f3c7df}
\pessHexLine{ea8f6d367848247d31fc87b86dafbb7439d72ea4c1cb5e9e58958234e96488b3c19f3b2cf63828f2d4a38e250f7aaeaff1f849980ca8ac54a1d0f5d5ed63543dd8da19c3497508ea85e3e104e9ba3af4d2872dcca1bf0a1d5a4dcf091feaf5bbd422b730b8acb8c5b0db43714783a1061b573eba8252e3bdb8d2bf679615f3cabbb3c378b875db1dd561669f39fba21c0f6a7df5c84859940d2c0af97907ef06}
\pessHexLine{a9969f3e7c7a94779785e31d07d12785fb6020e0c4fe7a38fb7fd114fe6b905f9f5b0ec4fc83e0ef60d4775afd07b06fb70c03f6ce38f611fed1a9b1bf03b40a79d091fd414c1b3207a1671027070efe6758baa9c74dfbdcaffe180eaddea0765f055380e004ddbb13ec2c8e434ae3f01aed15c5d3a870586d06b3b48bd62cba1ed2bcfdf2f435486e6e0ab502c5592ebeb6d36b2466b29022413dc28168b4e1}
\pessHexLine{6a5d1ae6867112fca098beb27c32a7819d1f96ef9dc6cc101c82b9e59ed9cabeeb8abfdde578ff59e49dab0aeef39bce687a24fd7205410df0a0c766427e4553ee2daf57688eccaf2925fd81646683e182b88ac27eb542c5573456886c9ce9fa871e0be6bf74f75ce1416355dd3889241c5a104d586bb93026e72f652a98a4f7c42f6adf8e33978b99cf075f8dee6a1cedbfe80533b0611f8643697f99de399b}
\pessHexLine{406cb7c606c8ee0a7468c76ca7614e1a31447d9bb641f1c1cceb89186a1bae3e6863bcd799f18e73a09755614d53bf7591963c38f98d0e4cccd6c8880cea0c8460cfbcab657b701d6edf86add0068f1dfcbbc1bb8b630ddd7970cbed71ad8e5e7eeedd3f7aede71d22777014f4ad942cc9d6ef8ddc6e57c2b1eac80b360f4e7ce974ce12bb4e128ec5dcd2a3d33b2dd6e71dad5a2b0797b7c3e81cce5a9a041c}
\pessHexLine{ee99169a777687be3be3daeaa6df5a72c4e3247a8a0c5c1d907b2ef93df96cf0ba360a4a75dce4acebf5beaeaf020ea3617ceeead88e32b5ad8ed32e515ee5a236cb0ab86be8775853e7a25cd944a704f7727a35bf293033c0f6234b474fab0660a9472009fdd648ffd5b3004879423f6a1cc3732c4b8c02ca8aaa830f6d6a5aca6cc172cdddaf990db4b47fdf0ce7cb0787dcfe2a4a868ce340ebc314d81dac}
\pessHexLine{86fb5514713ce2d147f85bf2bf01504b0304140000000800000021009b01f291c90700003716000040000000757073747265616d2f5175616e74756d416c672f5072696d6974697665732f5146542f4d617468656d61746963732f5068617365466163746f72732e6c65616ea558cd6e1b4712becf53d462b1011993635b873d08d002b2212d026863c5f69e0c65d41c36c90686ddd44c8f28edcf35b04fd9e4}
\pessHexLine{b4b75cf6903cc1def705f20e7a92fdaaba87332487b28d188624f65f557ff5d557d57c3a4e5ebad57d69e60b4f837c4847cf8efe48dfd4537da1d52aa5d3a22099aca8d4952e6ff5344d5eeb42ab4a4fa9b6535dd2e94ae50b4d47e9332a4cae6da5495534d5555e9a0956194b1ef3335368baf8eae5d9d76fced2e4b4f60b5756c71b5bf456ab65327e9a244b37ad0b9d24ab7a82f3c82c57aef458a7acaf97}
\pessHexLine{a7c53cbd2ccdd27873ababf49bf3b7e95f148e5f2a6ff22a898b15dcfe2d1b5e3a0c5b6d7d95fe59796c7be9ac2f5d51e8e9e502574f5fad74a9bc2b3fbeff85b1aabcbf50135d9cd9dc4d8d9d1fd8f4576f8af4dcd84bb76e56b0a78599a498d69352e1b07963b9e2a549f274fcbbe4f774eeead220142b768e662ae7050cfc44ac53ee5c09cb7c9524798b603804159f0baa7255286c2c017aeec9cd484da7}
\pessHexLine{08358737df5c3a1c5c91bea95551713893c664e99ca75219dee09d44ba706b4c18bbaa3d1c0075d60b1d3800de30003c4aa6a24afb94dd81cf660ab410231851253e82592b6d79907de2bdf01e11247da7f3da1b67093cd1452a94b16aa92bd05077f0c4a803e04b78a126a05ea573dec6908de9b5f34a0e51768eb99abd9f68bfd63b8eae0d9c51762a83d703379bc1e727cf87d79597b904ce21d0488ebc2e}
\pessHexLine{2bf60f04a3caabb94e099e4df58c6e665e48732aa6e219744c5f2b3fc4afd71a61383e49888ee84bf994ae0c3da5c1519c1cd2b79b5d4fe868186ef026044ee579bdac0b441617b88f8956c2bbebdcd5d65ff70431ba0c4713719418068a483128aa184f5485f814ccdabd7b5ca87b5d9e0bc72e4b3d337734b09bebe01a042161dbcdd8c3773f521878f8f01fb2f219dce50b7ecb5b9fd0f36158c56953e83b}
\pessHexLine{9cf10f7a36a20cffe9e44ff45c06c211583ca285fc3d0afe618518257670274f8397f42c2ee07f0f3ffddc390990b9a59eab879f7ea1c176a064d530daf87273c261146c7471d01c1a378778bd02e4128071c13b63928e84e97741252ba454aec7b929f31a098294d5e51efac1e4a9ef80de528a61b5c31083e0f8f13ed44cba8874e0dd47700362c1407a0ba60a6c309b56759e6785cff837c505a6baf08032}
\pessHexLine{38b00d677bc4162caf35085af992c547718ed7258cd87a3901464aa486d69a2b1030aaea25b397256566acf15a84e456b3b30254a1974b39e5d5ec055665fa26e33d7f8f50fd13b1e1cd1128e1dc0be78a86b77c2d273b836e9dd0c3fb1fc446dc318a07e0c730f50eeb91b28c2d06049de313500a6721aab5c80dacac8d5f0883ffa64bc77caea0ee3220d059328b96c3e59adeb56e08b823b60db897596dcd}
\pessHexLine{ad0c5d7556637770eae1fdbfe3ca3c1f362bd81612bcb8a777e7b51597524ef54cad56c57ddf2a9c809b64ecec88566e1dff82c864908de00c2fe8fab15050be05437ddc49b5c12e7a9d39996fb00c2e6f013a68100dea70b2b59585f270647a4edb0d4f8b1e36332df97670ff6a3327f0509c65ec41d339aaddacd82c319c32e243b6752463d60507a35cf4db058b8e25118a900a5c97db3a52ede83bd2118a}
\pessHexLine{acef909945d0f94ecd968f9c6b4953fb4bbde286cdc6ba1052a65b1742ce49b6a1d8716bd426d0418de38462b3ac255d8d0f09bf68863a6a3f7c5c88924f93d47872d4fb08ddc3fbef694bf94255d853ea8d62daed32d02a122a89cfdc2c8b3f7557cea26d2e10f1227b291e9ceb4d737a77f07257ad0484037665e0e0ce90831c87a008b9aafc1b110ad182a6fa744582f98db4dfd08e79bc215da83bb1158a}
\pessHexLine{dd41e824c18c19d38ef995bb128c425b1b3b386e2cc7419a9395747c91886c07a85c0f2c374ae39b9a53a4db2ef6304d6a44a6ef56cc30713fc3998fd4b8489d58c752ec3c5c702002cdbaaf5a29f9f5434344a6a4f092612df56ddc3a0cc5aa8937c3f8eb87118ac6bfba6633549b0cf032b24123b85de908ea9657bc6a55570b8959b2259cbde6e1df60abf81ee102246e77c42c302d6e0f210eba42487a5d}
\pessHexLine{4cb35871f80aec3e2b14dafc11f7fa428b7d237dce8c28289710e70c8f3ea893c783a0d3638e3bbc915133a9f1e8105e440a8ce5c5d0302661656a9f1c9b47c348baeeee11ccca430f094eb91e563599ffa9a4fa78e394f40b4ba343db026566b183067629aee051d249fc6f95a8cbc26ee91cecefeca56753e676eae30132c755ba408c5a0205127a55ce050b4be31d3e3c67d2f5d2f3110ed676e68ae93e58}
\pessHexLine{87ba4dce9f05344887281c00ef8b2f3a37edc1a8cff9e136e49faf195bb031165cf027f79cc420e662013202b71e77b1ec7fffed8a81ac1d49d399a200eb0c2c876c7b9df1a790baedc121242fa4cbf9d4bbca11302aad21ce05f50b3df39dc3ae7a6a4cbffe6eb587ef764fd83612be42dab7d2b7b7c124c071d556a25c20f79bf2232fa5033a72f09b87e4da5eef7efba06fb1a12b1caef6b2a054163a6644}
\pessHexLine{5e1eef8070c9563a3e5329fa3a1b0b5f32d4e1df281ad42a05fd4132df1e48f3477b8aa6b3bbdae80157a84365977bfb4f6ea0c235b981da9c72b269dcc2b55936f49d8fed3573239346997db8faec5ccbba37edad0121e536a91158b8f32490fe8a2b2523232d7dec9eda2adf56d4b39bdadcc6770288dd68e5a52eb9b28759f9300808c4e66ce7dd157784b759e8f230946d8a7a636df7811b66e56dd079c3}
\pessHexLine{660d342d41ba82f431849adcd4762a3fba5fadfd1f504b030414000000080000002100909737104d020000da0400002e000000757073747265616d2f5175616e74756d416c672f5072696d6974697665732f5146542f4e61746976652e6c65616ead53cb6a1b4110bccf5774c8453a68647cc8c1c10721e4c4e03876ac90a369cdf64a03f3f23c64e9efd3b30f592404128840cba2eeaeaeaa2ecd6762e9c331}
\pessHexLine{eaed2ec3444de1f2e2f2033c9686ee0883848531d01513444a14f7d448f18d0c61a2068a6b28c222a0da115cca0b305a914b0498a0a1a4a2de70977690b9de6a437077bb5cdd3fada45894bcf3315d9d76c19ad08ad95c08eb9b62488850368c07da061f33f7a1cbc52ecc563e446d75d67b4af2f1662deffc2b45edb662e844e6fcbfba9f7c898ab9cc67efc47b58b38c94d135189b19d32403668003df762a}
\pessHexLine{153aefb44203373caad91ea5a32a3a0b51a7d16c7dd479674179978ae5ba7699628b8a4027082797e1963d1f666bc56f326ac7766e8e62cf2b5bdd599b722c2a6beff83e2dd72db93c72715885c0e739efcad11b43cd2cecf872f3a71f8b07489db68f825b63b7dc7948c4bd0d63a912531d66974c078add9257e60ee878714381f8c1db685f9f0cbea528bb0b3ab494429574e6ecf03ad8b28ee852eba395f7}
\pessHexLine{1d4bc1b6296f43c9b8e19c308fbaaf1a3f83d581e964ea34d10155fef50874088c56f9fd76855e24d45b02531b32d5507bf276e2232a4309aee06bf7f6a5624e61e2f8172637852b01fcf9ee74c6785c0e638bf1929f3093ec798c48135e770a923478f4258363a06b461a0328bbe8bccdf45193232d4936e4234ff51ed4f084c8ff8cfed8a7f49c25a40a67730aabde92e31d6a54ff168d7313f8ae16e1a5cd}
\pessHexLine{fd059e07a8677a79ee07feda9a91c4d8eee0facf7ae4087e32e22cc569c4a866d5a803c4d608c151abdf7fc8d34f504b0304140000000800000021000b4c801cdb020000a60700003c000000757073747265616d2f5175616e74756d416c672f5072696d6974697665732f5146542f4e61746976652f466f75726965724d61747269782e6c65616eb5544b6f1a3110befb574cd50b7bc08972e8211207824815}
\pessHexLine{89244da0a7aa426677602d79edcdd806b6bfbeb30f56d0260aa9540e8b1ff3fabef9c61743317165457a930718a4095c5d5e7d81a798e10c5529616c0c34971e083dd21633299ed1a0f29841b419128c4b95e60857f2128c4ed17a04e521439f925eb195b610f87ead0dc2ec6e327d984fa518c7903bf2d77d2e58a02ac4f04288c265d1a010655c713cd045e928b09db2211663b391df48173ae82d7af974bb}
\pessHexLine{907317294579cb7f1ae95e05d2fbb39d1f54bd969d5767ae18f507f39de5f90fc95a97f36c676e87a4ede60deb89239437dc38f9550594dfad0e8a2af98c9adbb87fd769a62a17839ceb8d55211237e862f8497c86e95ea5013a36a068b0815b373d4f5d511a0c08b681c17beb03c53468678558b005611ac9f39da900f7a5e25232d839ca60ed8c614019ac2ad0acbf9013e270f2f0b800bf53652d4865f42f}
\pessHexLine{f4a2cee458a5da2a03d651d19c67503adfb0332c7306d097e84a24151c810a805ba40a763a0bb96cc46755819e058dc72474cb2ec08294f56b4e73688eb0ced64863502bd6b8c70e5fa7418345a1e0651d5af365aa298d3a2c575c2f55ad1860e048a5063d5cc363b3ba77199a0406964fd83111c0bf01daad26670bb481cf3b1f796703524918549d3881ebc6d8d99b26c34cadd0789eee36efc10bd8f038dc}
\pessHexLine{0858438f076e38ed8899e740d17227b23fa375c1f89e76f0e3a03c59778c96ad087ef22536e2e82686296857af5320b12843c5998f0868cf4ef1bd4b6c99575ea7cafc3f6a07af90293be91fc54960d4980374c376a057523b7430e8a4d54f957c892b56fb5d7d3b7d897a5b47f65551b0e9717b92be3fb9da1ec99f4fdf53da09d0d169bd3d9c43e0508bbd7e18789ed89807784363dab42cbc89eab9b67d6a}
\pessHexLine{90d4a50ee6f5be06d0bf58d234cf498d8e70a33db39c745c9dcf49d2e3eea5f6574df174bfec6a5ca6caa668c4d909cfee795b9a6c88eb101d912804daf6f38107e637504b030414000000080000002100cc15eaaff0010000ea03000036000000757073747265616d2f5175616e74756d416c672f5072696d6974697665732f5146542f4e61746976652f496e76657273652e6c65616e9552cd6edb300cbeeb}
\pessHexLine{2938ece200b352e4b043801d82a0290274ddda650fa0488ca3423f0625a5c8db8f96ed603d0cdb72086489fcf8fd70d98a6decaf64bb7386462f6075b7fa0ccfc5e023aa5ec2c639a88f090813d2058d142fe8502534508241824daff4196125efc0598d2121a8040693267be42a1b20f3fbc93a84c7fdf6fee9c7bd149b92cf91d2fa360b0ea8bc689742f8688a4321fa72643cb0be8f94b94e855cfcc675f2}
\pessHexLine{3b596fb3bd6092cfbb837c52c3f9cfe5dbc85701434ef24165fc1a0d3ac90f916c3e7bb931afd1862ca646c58aff3aeb9f6a6f9f422cdb0fe223ecc30589dde147768462e9ced5990e0312530f151cb4255d2ca34fc4c461702fd29b22033a8694a9e86c6380923041881049698712f61c93d2b9283763bd45eeb1437875b411c7ebbb919954488cedd500f889116de880dde2fc4eaab8dcfac12ece70a4de73}
\pessHexLine{de1d9b286b5241794c9c3efeeec274dcc54216e9300f98ad132106cd8994ac8ebc1009ab94c1a2165e469695e1a46394d69e0847dfaaa091e5c470963a53e46c1c7a8ebb4a4a1298e9b41bdc31976d27939b714082357caba7ba1e0b6802df30e505ac05f0ef67b059d1756ebbadcfb05172f468466a98e72d7be9d4351626c9405f18a999d395e8fb7ce57b6954d7b1adcd7bcc116dc7baa7054df380851018}
\pessHexLine{4cfdfb0fdf7f01504b030414000000080000002100c8b3e7abcb0200005407000044000000757073747265616d2f5175616e74756d416c672f5072696d6974697665732f5146542f4e61746976652f496e76657273652f466f75726965724d61747269782e6c65616eb554db6a1b31107dd7574ce98b0db17281b6d4e007c72425904bd3b8f4210423ef8ed72a2b693d927ce9d777565e277693401d5a3f18ad}
\pessHexLine{349733e71ce9b02306ae5a912ea6015a591b4e8e4e3ec26dccf1125525a15f96900e3d107aa439e6527cc31295c71ca2cd91a05fa96c8a70228fa0d4195a8fa03ce4e833d2638ed216029f4f748970793138bbbe3b93a21fc3d491ef3ef682212a233a87421897c71285a8e298eb813695a3c071ca8668fa6521bf92363ae8397a797b3e94d7aa5ecb0b3b47f228af5420bddc37fbdc45d2486f4bde338bc3a7}
\pessHexLine{683835f3a20956ccf3be13be9c3a7084f294e5915f5440f9ddeaa06825fbf94fa76d10e2b0f34ebc871b16555b55b238a92634f303071718c04d9266b8ac78221dc02604b070940b31e413ebc8a852ff627d2d16e9b4534dd5762552d64f380cb44fc5d41ac2a6b66b2088ca79bd956fd274709fff38fe7c00b3ccbac034045c768f3f1d7d789070eac2147016b97dd0e8217336434a26132a0b716baa4c5316}
\pessHexLine{7538e08dac8cb9b6456a4d581f735c036592a8586842f00b5579997c689541cfdec66d7a9b6533e4703363231127311867aa18d498edee310bdad9472f97688c82d924acc3470dcec11ae668cc3868b596175a8e5456f27c5d56ab5e5db91ccb36b42cef707e5b00ff5a68e79a9c35c8cc76a1c961ab04a48a30a8ba7f1bba29d8d9d3d4e1528db1f4d0da6dbf49068edfaeda03cfae80163bf1a64252c1511d}
\pessHexLine{d2edc178c565a39db832ffa336efd302ee5f9db41179177d6fbb6dfb20416efcbb692ce3eef78850f323b41cd5101f3803976c81da1205f5a968903fc1c85e625aa2a9c20aec9ad016cbccde0c53932ed09a9473426cae90dff0d4967a87e51df4edbfd5bc9aaebcce54f9ff546fbdaeb36c74d8460ebd94f59cfa866a36c2fa0edce9829f85c8cfcd2c8e75f017f5e9d92cea795dd9af8c690a3184971cf464}
\pessHexLine{a17f6395e72aef72fb164309b479fadbe30df80d504b0304140000000800000021009701f3a2ee010000310400003d000000757073747265616d2f5175616e74756d416c672f5072696d6974697665732f5146542f4e61746976652f496e76657273652f4d61747269782e6c65616ea5524b8fd33010befb570ce24073a8bbea8143a53d94aa452b2d0b0be5bc9ac6d3c6c88f3076badb7fcf34714b0b1c4044}
\pessHexLine{5664d933df6b3c19ab456c0f6c774d86515dc1f466fa161e3b43f784ad86b973d05f26604ac47b325a7d264798c840170c31cc5bac1b82a9be01676b0a890013184a35db8d54d90059eeb7d611dcdf2d960f5f965acdbbdc444eb33317ac09bd1a4f94f2d1748e946abb8de081f56de42c751872e7e76ea73fb1f536db3d25fdb85aeb073ceef55dd8132752a51e45f97ff62c22937e274ef5d76033f26161b9}
\pessHexLine{ee6cd673f32dda90959a8c5fa9d7b07cc15a9a8743f098d9be40dcf6ae77148831f731f45c20f44aad1b9b40d6b9448cd603fa1948ee4480076c5b670520c721c7c8cfc8069e23cb2c8e8105f49464087429be6c57b1634bbc660c493a7d712e4d31d4d1b75dc68dcc25519d6d0c47476358ff517783835cba725b6cca5187eeacad5879934a1a1a446799a723ef11be6ff3a0e4a9e0976c9f4a7ca3c8583b4a}
\pessHexLine{30838ffdee4334e42a18053991ce4a817c230a7bcb3178122933283d32d64cdc32653c9aaa6036148faea94ee5102a5d582fe02ab885244397b6d36034f9361f7e96f7a8475cc93bb2cd8d7f2f89e90176c544e59da41353a5ed95b22b3e91792b88bf3c3583bb1df13995dfa4c0df93f7722f1895a260fadf3fbc9b1f504b0304140000000800000021003d1a9368390300009c090000400000007570737472}
\pessHexLine{65616d2f5175616e74756d416c672f5072696d6974697665732f5146542f4e61746976652f496e76657273652f5265736f75726365732e6c65616ec5554d6fdb300cbdfb5770d8255e13a5cb801d02f49005e950a0edd62eb7a230149b4934c8922bc949f3ef4749ce579b7619d06d3904b2493d3e928f74b7930c75b532623677d0ca53e89df63ec34d5de025f28ac1404a08460b062d9a05162cb94589dc62}
\pessHexLine{01b52ad0c0a0e2f91ca1c74e418a1c9545e0160ab4b91113f2120a1cd9a742225c5e0c47d73f462c19d46eae8ded6f62c118799974ba4952eaa2969824553d213c1065a58d233fae5c5d0ee48c7d37a2144e2cd0b29bf331bbe6fecc2ed4028dc5a4f1e7c4fcafdcb945ab6b93a37de1d650d36b85ca59f6953bbcd2054a46066d849b976c50fcd442b923600cb22f546636c8735d2b27d46c73e9bbd63249ba}
\pessHexLine{9d77c97b88b40017141282a7053d0d259fa142431c7c0f42a2407924c9984cf8c87307536d96dc1420b1985127850567b8b29e0f5d9aac024a6534b51d5488d3e1913f48be64c988505731a8773548800813945acd084b3f61b1d4144b388b72ca42ab152fd1927c7037f3e6784e990a34634f8860cba6fe7449ab9c6a5c3b3e214559cc9dd08ae462c482a2502e65c9d799f942414b41df9729857e02f46be5}
\pessHexLine{c2e4b570c0b0acdc0a54ca42f586da3a380b2e00bba566968a2fd16905add2f713fa67c01e224fd8f4d6b79b457b444e1b2c0ac9669edbbeeb50533d84f2c718e0a69e0862497c4fe0137c00c5f2b9d6d4b65e0a27ff8557aeb427d4db23d3b0239a5d6296faa0931541f2aa922bb8aaa513161dc347c7caca9081f4627454283de573ae66b89f489450d4f0ebed818c20cc12ee1ea62e2a226bfcb3e09505a8}
\pessHexLine{7b72b234587077b85eed2dcde09f19ac68d950ca6dc007c228cb7b3f601d18854191c29186e5c129237b4da62073da57eb0169ac716cfce005f93320dd379b2d2a759b4733a4c3e7e9404b1b9e4bb424e46fe114d64aec632b92ea6f2aca46b18eaf2aa1014cd367e3f17263f609ae210ecfcf41119368c414a2e676354f6d8d21a8620a3e024af23fdd8a1e7e27c13d602fda9710d75af50ada4fa7fda44c7c}
\pessHexLine{f7298bb99e1bc46681db6c93737b77dbdc6f15be2fb17511376f4bfae8b5f6636ea3c416ae9b14fbfc96a3ff560be95f723a66199116e28a3872faa909192f8a276fb6db20507bb549c7ad125445f8fb830fdd2f504b030414000000080000002100986cd2d2fe030000320c000035000000757073747265616d2f5175616e74756d416c672f5072696d6974697665732f5146542f4e61746976652f4d617472}
\pessHexLine{69782e6c65616ec5564d8fdb3610bdeb574c9143ed02e6a67be8618145e32c36c5029ba4bbeb9e82c0a0a5b1cc4222657ef80341fe7b871f922d7b9d7a9b00f541b0c8e1f0cd7b6f285e8cb21bd56cb528171606f9102e5f5ffe060faec07be40d837155419834a0d1a05e61c1b247ac901b2cc0c902358c1b9e2f102ed96ba8448ed2207003059a5c8b1945090996e6e7a242b8bfbbb9fdf074cbb2b1b30ba5}
\pessHexLine{cd55b7174c90d7d9e822cb6a55b80ab3ac7133ca07a26e94b614c7a575f5b82ad99f5ad4c28a151af6f06ec23e70ff3f4b719c10ff98d8eef534921ba591bd252ed81fdc22fb4b0acbf5963da220663627b6f9ce4529fe46e8dc09fbafe1f77cab9c654fa294dc3a4dbc5e8c7eca5e416402a850500d6a6e498d562a45920bc92b98d1536fa1e233ac4c964d16c240cd29841e22a78046abbf31b74249c8175c}
\pessHexLine{966840c96a1bb2c455a0e63167da04725537ce6291cdb5aa814be0b975944a46406ba50b067764381fa88c08c92bbe36be46b5261f3a72589b3521cdde29a705ea1101d362e37151c45a90c99ca5254dc573214bc00de62e649c6dc3de7a26acf635b6f858f0a0e4351af235ee939afea6ad269a4b3357ba6e4d95492563717c4656379117cff7086e370df58f099853bdbed09fcd8e9763eecb11ca42104a21}
\pessHexLine{2d96d46991510684f0cd27dc103bf81992390b9c13f56f8360f791f92f4af3bc2249aee063f8f75e15587d852f924608f4d70ce83798a9624b037d5f51e79704c52eea60d2daaf8436df805cd37507ab82c3400e87311fca95d04ad6282da54d6bd81dd5a08904cb3d2b43b80ac169d38f2d098307478218f001d7d9d13cd3b1497c5cd0a2b3355b8685777ef676e9c4caa708a5b164893d58c328ca132e1dbd}
\pessHexLine{899df976f658f028962123f4bddb5a92e4c3a05aaf49823849920aeb9ac3726ea341a631f07d803335b83c57a0b9d0c67a3f2959fc5f421d582b6262be88886bb8cf2f5c1fc627f0fb31bf84bc479963b13d68d7d4ac14ece45c55c5413c8deb357cea73e2714da3ec9f290037d472475672fdf769b2d6b476154c6110113f679eb6f83815aa38f6d684bc837563b7fbe71a1d443517323a4b14de7b14f0cd43}
\pessHexLine{f76c3f75e906cf9a8a502753fd00f10fd8eeb6fecf5684be7bd2d8e0d79ddb9f3921869d335e26b09278def9918e6ebaddd00e0da7a9028c9b69422e2807b1e43489e9d174e2f1a2f0073d45768746bc2559ffeddc7d2ebfa56bd3d2d453f8a4b007a745b79a46f739f7057db7f25d7296a7e327ad3fecff5d60c743abd682afba8f208df57c4124742fd3b445eae403e0d7fd9e4c3002e86e6f7f38e0dc6b35}
\pessHexLine{a0662ef558979182939f95479ff8845529aa148658a25e7a0ac85b27b67e3dc754c354fa90597f8180dfa72f3670ce658e5576f696cc6cebfa1945b28cee17e1f1825bce3f504b030414000000080000002100b3182ddf7c0200004a05000038000000757073747265616d2f5175616e74756d416c672f5072696d6974697665732f5146542f4e61746976652f5265736f75726365732e6c65616ead53db6adb}
\pessHexLine{40107ddfaf98d217abb1d7a90b7d709b82639c5248d35cfc168a58af46f6c25e94bd38f1df67b4525ca724b4851a0c2bedcc3933e71c8d476cee9a9d57eb4d84812c60723cf90857a9c273140d8799d6902f03780ce8b75871768d1a45c00a92add0c3ac11728330e1c7a095441b1044800a83f46a4555ca42a4fb5a6984f36ff3c5c5cd82b3598a1be7c374cf054b14868dc68c1957258d8c35694578a04ce3}
\pessHexLine{7ca43a61633233bde6975e1915d51603bf3a5bf20bd19e595f2768e2ff537beeeed12bbbe6d7185cf212c3dff5dde4e23f76cd9d477e4a3af299942ed9784875e99c666c3c7a036f61f12064841085ad84af46240f6ac81d015c9db5d5eda824b514d6592505119d2da115d30a83810cc243eafe7846540afdd20b1b6ae7cd933a84219d6952142bb22ca08ccad9769a112cb6e8771d39a8008672905a62d779}
\pessHexLine{4c8326225736449f721bc5a656160d528374362443d5ab1d89b1765ec58d09bc9db3f75aa33102eeead84d524ae56552b1c42df5971dedc07921350698c28f7cfade0a5230a0df2017d2cd938e7c915f0cf85db73205bae7fd2a22f24ecb1eb0286060a997b80b9866bc433b7847df310cfac99e7ac1163cdfcc5d8870929ba1853b820ff00e2c971be7e8c39814f4345035f035f1030f64bac6abb422a8931e}
\pessHexLine{9b84b4f01e5053fd7101473d18c14d9e41f5d8443226dcdf80a575af224e4fc80142f5f770dbef31847dda7396cafd3243e8f34cae74a7e7aeb4353f092c50ca29067a07b74634a5a8aa034c7c6828bd589da66a8db1ecb68ece9626e9a81ab25ec5dd302fbaeff1d868ca6d9b9c6c6218be6047c7f3c27b1b087af88a89bf06c893137f2c551de0f3a72fd0723386b66afffff0d13c02504b03041400000008}
\pessHexLine{0000002100f3126ec1a90400002f0e000031000000757073747265616d2f5175616e74756d416c672f5072696d6974697665732f5146542f5072696d69746976652e6c65616ecd574d6fdc3610bdeb574cd18b04d872e0430f0b6c50c3705a036efc59f410180bae34bb4b44a26492b2bd4d7a2dd06b7f417f5b7e491f294aab95b78e131468d780e315c93733efbd192a07fbd17155afb55cae2cc5594287af}
\pessHexLine{0ebfa3cb26e73316754a4745417ed19066c3fa9ef334bae28285e19c1a95b3a6a35a642ba6c3f415153263659884a19c4da6e51cbba4228bf5852c98ce4e8f4fde5e9fa4d15163579536933e16ddb028a3fd83282aabbc29388aea660e3c92655d698b7d42d9a63c2a96e97185478a9535e90fc2b2c103657555149c5fac90587ad9cca5bde2a53496751400044af97a90972773fd00e2be2a831d27a383fd6f}
\pessHexLine{a26fe9adb0f29e218128e4aff8bb5286aa055dbeb921d3cc75d558a9d844d1a606aa5d118684cac900d7d07be6da0921355590542a5190c873c8eaa4b4422fd95255b31616c2a4d18ddfca8f9c3556cc8b5174cd56046133d451b065526d96fc580b65b02bf5722a51b2814578503b9e56ca9d0bd0863307ebcadd2704a64a156bc29efd1f452e4aa1518f96a5f4f8efa5ca0d352eebf9da67a091a3366ecd31}
\pessHexLine{92499d35d2a684e89d6c2a6f321b365cf448b1a289e336a187156b8e885cfc73c50362b211a5f420ed8a241ac270897a802ed4b2601f8ee8e3e080f711baaa7dd0513ca137204e2514fb73f87e0562139c759f78a5dca3eecca73ffe0ae7929dd93d48cd5edf3ebcfb4271c10bdb36ee205e0bed971cae5f4eb6041a90d36a71ccdaca8544a4ce19686c55d9967bb8d733de6b33e43ce7c5e6d087c0f46ff867}
\pessHexLine{4b02459f7eff937e561255aecfbbedb1ef0283ac7d4de998d311a52d91339abe0e2cde2deca89d7be85d47db209eb901718eaee96b87e51ab307d8deb1b1ac018d940998566668ad4a633682a63b57091cda36342d8030afe0a051ef7ae6be7f87dea90cefb939030ea59d01a2c9247ae476c86b21d63847f183cc01153c3ce91aecac5d0d8b53541787956bb94493369ad3bb9660bf2749fbb42f0af8a0c44c}
\pessHexLine{4adb106d792718f0a384c360c08471308b06a36ddcfeb087ef4e83eb22738e4169d24f8fb14d42c7525c699115c09cd0b9ffeba72ae722a10f833ae1202ff2968bdaf581938e0322660d869d5d956ec2a6a583a32e485c0c78fa12a3e59052aacc6efce6d1c71788a7b84ba40b3a02eca19ef1e1205c1bc8df135be8bb7687881b83067d9cb5bcc47e921352856422b3453b4b77dc0da5c0027e795fb7890f15}
\pessHexLine{045a295c9bf47acc82a0331cd2f2f165ba7a2ae3cd989fec90b89d9231ab7ba92be58ac0b6009e9e2a3458ed2e265758127c126f20d36c5b8c240df90df0129a064d473329d58c5b841fc3ea3ff7d4a9db7572d7c8fbaebbccba2c0733b21f8a93298628f0327f53d78352ed6ae755f242377a39777b7284381bbaa8576b8bdee9163b7df59dbbbaef9ff7f533b67e9ab7b7b83bf1c519ee0af124ebf66eab1a}
\pessHexLine{bc7b91d0fed526a785aecaa72f33f72e86e1bb8655c666cf8be3a6865004114bf8bf7d2d809ed7bf1c5db4075ed81e7eaff917dba3f3fc3396f7316fb4bbeea7aeb331d99f38cf7d760cc359f8e905739f77e91282616a49a7b4bfb7f7e8996719de1e3ebbe1769384b74d17b78fb685f2e4cbedffaeb582d2ff4dd784e0cf5e128cff276cbffee14978bc796dff1b504b03041400000008000000210009b915}
\pessHexLine{d2fe040000970f00002e000000757073747265616d2f5175616e74756d416c672f5072696d6974697665732f5146542f536f757263652e6c65616ebd57cd721b4510beef5334c565974863c7070ea6429570d940958915cb143754a3dd5e69607766333f7654c5992aaebc402e1ce0c88bf0107e127a7e24ad65394849854ba29de9ffafbf9ef6d1303b53dd528bf9c2425e1670727cf239bc72155e22ef188c}
\pessHexLine{9a06c2a5018d06f52d562cbbc606b9c10a9cac50c3a8e3e502e1841d43234a9406811ba8d0945acc484a48b0745f8b06e1f2dbb3f3979373968d9c5d286d4ed7bee006799b0d8fb2ac55956b30cb3a37237b20da4e694b725c5ad78e9a391b6bd10a2b6ed1b05717376ca29c2e915de32d6a835992e714f9de3a07ba5a9f1ee46ca3b5afbb03fdece1e04cd19144690dfb9a5bd23b53d258ed4a2b947cc2cbbb}
\pessHexLine{75f67775d5a1e656e927dd68645f515fb1efa5b05c2fcf842e9db0ff29eeadb371c34b6cc9dbded1edf6b6317460983dc5ec68f849f629dc50d3975c2a294a4e2cc2d26943e00041e539218853925ba7e9724e2900f53d3659764e6c0263f91c01df9012950ea88e5ed66b7fc32bde725d0d5606fc61a9a4d5aa69886ddd82623303e0b2ca3cedd67e9b25743ec40a2c170d0be1d54292f799b0431d98401f12}
\pessHexLine{ed9dd23f7b93461872a1eae4259bfc301a53e4ebea1a061e64d170ff05c20007831dd73e1b32276ae1bd692e4dad741ba5c89c5d089319de2298c00c28530903fd255d181a29d8af7afa7941f202f5cdca64a2162929595228cef2194d198311fd4c75287dbdd7cc80bce14be56ce1411ac2b5b2312a2ee7a4c76d9854c6755de3434fc984e46400e1218a0125061475eab30aeb08c028d8cb555d1bb4700a2f}
\pessHexLine{b92de8bf6ba40a9fbec8004ee0b3f0c53a0147909fa4cb027e5c6b3d839314e6d506fe6da429aa10334de44ac839bc7684a6079f826fa80c09ee78be33d489c58e7c6a5e36d469a770157e7de79bb1805cae82dfe47241b590940d6501f0900490000a940cfd0c2bc3a9f0dee233785e14b10c791f1cb6496e1c723b86e89419579690f72a9bce6fa962218c7cb6248848197c5f7d010b4eb5a25b87e4c7176d}
\pessHexLine{ae477aee43f73a49c810c33de641ae2858ecc6552a29f08840248b3676d31cd2b5337afda89f77b02fbe7982aee9f50c24539adeca9d008c35d6e2cd1e10c48ae7a57272dd53f7bffe0ef1e0feb73f4086eff7c684ecff02c70398c28b2fb7ac3051d168137679a8b9181c7d0f60a6fcc25091f19008244453fe2b2b32a9e4941f6b70aaeaa9877f4aa827031e2a7c9d6cacac8436ded8b87ffb6730338060c6}
\pessHexLine{ee3073fff6afa287aea339bf417218d94519458c798ffa4fd3fe3288ef8be407726777f1248d82a9ae9b479363f570f427f8f6f4d038a7994f2974ca082fb09d65125cdbfa9f52ddeac59451eef5834336f2a42cc3a866aa1ea7e8cd0e476c91628f647adcb2e07ba77692581067dd73cf0662453c9b46764cdccc083f8a2c79c446b490fff3b79f3541a3f062d45fd14754242582a5482d17b6059ad3f4c653}
\pessHexLine{c57dedc3984e2f21f0daa3f078b0df095a9b5d584a944f972eb85c8259126aed3658dee29e1d9986a8aa9674703058b2f83838877d65647b7e9e04cc4f76cfef01ac7e4d85fcc9ef01d42892a0d882017cae69095813bbecad8e3043da30306c59714dba13da2f00714fdaaeb554933bfef43b9a46b7ec8fedf728731cd01f369d8fa395503f6f29dfe6f47a96f4c76c9ef706dc4309c8378db6994379aac846}
\pessHexLine{b6e84d5bbfac1177fa0bf2c35dd03fa165e342ebdbf5a6fa4e0856dcf9683349ae969647a9c5321041d31f94bdab2c43dac4fd3f07ecb3ff02504b0304140000000800000021009c56d753270500007b1400003c000000757073747265616d2f5175616e74756d416c672f5072696d6974697665732f5146542f536f757263652f42696e617279456e74726965732e6c65616ecd58cd6edb4610bef329a6e845}
\pessHexLine{4aed8ded430e6eddc231ecda80f36be554a4c48a1c495b2c77e95d52b61ae45aa0d73e41dfa2f73e4a9ea4b33fa4e8484a4c250de2832c92f3fbcd7c334b3ddc4d4e74b930623aab60900de160efe011bca873bc445e32389612fc430b062d9a39e62c798912b9c51c6a95a381e39267338403b6075264a82c02b790a3cd8c1893945050d1f3899008971727a74faf4e59725c57336dec61eb0b46c88b64f761}
\pessHexLine{92143aaf252649598fc91e88a2d4a62239aeaaba389653f6dc884254628e96bd381bb12b5d9b0cd9135e19719b44714e81ff1f2a146a2ed4f4549126da5eaa232e642fbdf67283f88936c81e5325d8255fe8ba625762aa78559b4d0aaf2a21d99950cff50d7b2c14370bd216963de7c2f453b99774f512e7682c95f2e1ee37c9b7f012b3da58ca07284af70f031a4d8768ea347221a1a478a871c6de1f483e46}
\pessHexLine{699364e49bc8d88a1e9067957b25a96fa80785aa704affbd2cd9cd748e501acc8445b9f082c16792696da882bc42b0a5141583d14c58c8b45298519b3b519e5535852143ad832b2a1ee8120d59d18ac474e2240bdf41c40dcacc905b84da1163a28d3774469517145665b8b274b360bec3152fd0126bb08b5dfc1a5546ad46e81e52d2945551d6151f13912c054b81104b8c98bb642416058f90a50ec034478f}
\pessHexLine{c240c1213ce5d51006334a882ea8407040973ea7703938805f410d87709800fd0d62306d43b1eb9a40b71744f8dbd3eb5acc9dd9ef607f386476511430b89e54ae8bc233155ced78d4c8e891370ace13cb1c7a3e90c13dbca868df1b82c323182fc8d68cfbe671e9e5ee66b797c782c8990baebc81d4b9f3705050ce6b48afaf67d2ca665c4ddb827d1c9898f2e013736ec05b8fef3d8c3571f477ccab0663b2}
\pessHexLine{616ee0172fc57859ca45ea0453fff5f55d41bc25f6d02ad16a6a8ecdb47f2b4553fe62c83c73ee5db43b964278e113d26192048a1092815269204b5802a147de68c3334913e9109ef96f4f2814f916de440ebd0d918c75bea01baf94a8c8c08930594d132932f76762232b9c1e34d60634cddb61cea41fd66daca1530646df9cbb0ec9b4ac0b757e97a9f4d06d8ff870b4cadb6003d55c18ad0a9aabf43c7a67}
\pessHexLine{17341b0dcdc2ca8fae86e25a05d65cfae90a3ea5aefe0aa363803b108319362d0eabb2cb24763a317726818790c5e9d9713bec10a641a447ebb611ad89b1b5db41b80f2beee4d14ca2381536a6b35de7de07fc2d4d273d2b46258334f27f75b9ecac5938af57891617e91ac20dd6126eb85c5a5f0539063181739ef3829bbc2536297c39ce884963866ad249960e1a0afcd4397f56c21aa8280584bd65cf4a6e}
\pessHexLine{adc8b87465c58950e883d93814ef2277f41e5d3743934422be1fce6abde298879fd2b52135ed13f8e557fa87836a6358e3bef701a0295d6fc56e11bb094aac60ce658dd4862774a29378eb32f84005978326e83d08b150436c9148248782777ffcd570e8688b53c20addee58f44db91f5baf71f0c10e0ea90505921e2fd28c5e6d2c583a2c9387758a24f6ef3f7e34890a53bca64e99f43c7b34d9382fc31de8}
\pessHexLine{da71b7762230452d53ad68b6798ffefc998bc9044d98265b54e1dd9f7f2f67c176a837559bd40af0dabdb11cfd18e0ea514726d46fee5dc29da89d8d48db25a6e1b78136db16a370df83e4e1f91d8d5e33fbdd6172fbc1ff594e5aea2b3963f9172e7a55a717c2e58472197ef92de2733fea02e139f8b143e11a8cde5b2e9fbe503682f4d9f6896fc92d968987e36bdc2871396c51bd077e8b6c6e887d1f633b}
\pessHexLine{c5fd51d0ff6c023f7c4fb3461465caa54c1254b9ffe8f183c67f504b030414000000080000002100e69ff297860300002e0a00003c000000757073747265616d2f5175616e74756d416c672f5072696d6974697665732f5146542f536f757263652f466f75726965724d61747269782e6c65616eb5564b6fe33610beeb574cd18b0524cc22871e02b88013246d806c3689b3eda15818943cb60950a432246dab}
\pessHexLine{bf7e4714ad68bd9b8d8da23e102239afef9b077d769a5dd9ba21b55c791895399c7f38ff0d1ec31cef50d602265a43bc7440e890d63817d9136a940ee710cc1c0926b52c5708e7e2036855a27108d2c11c5d49aa602965c0f3fd426984bbdbabebfbe9b5c826c1af2cb98bde173ca3acb2d3b32cabec3c68ccb23a146c0f54555bf22c278d0fd5442fc503a94a79b546271e6f9ec5d4062a51dcdbe946d61fa5}
\pessHexLine{27b53d56f709d7480e45d24e6a92c11fe7f618c5ffe0f37895c364fbed61e21cc60a2be955e9de50f8ec951637ca3cd88db8543e417e43f8ca128a4b2e2cf187f4283e1be52535cc93e232dbbeab74271b1bbc98aaa5913e1017d0d9e92fd9af70bd95a5871ba64171b156913ab08b5893a5ad6a8d1e81551816ef8df3144aafacc9b26796202c03b9f62e89b8c827948acaa03c2cacd676c3555e34a0b84b16}
\pessHexLine{ca480dd3bf270f5cf7bd2d97114aadfe4517dd1a4b55dccea1b62e327a5aaf18441fa6ad91a4b704d2434b5a031b35f72b111bc4c80a1d371d0e89489fc9c03349e316ec6697ffcc58d3a20d5e16dc870e13c6d4281aab4ac2cbc277e2b3046f56301c6aba7a839125596ac670019fe2d7473b479dc3c8f0c9bdf47906fc1ba1592bb2a642e3f93ce9885be3916a422f5bc7395c44616b2ea3873b59a0763c81}
\pessHexLine{12ad3b4f2c38343706aebb4f3b6ed8ed98796743b2ae7503d350f8a646815bcf67bc02170423e64cf0ca47b4817f92879301d821c899c3973d08e36108f9498cfb5599ba9ade63ea2706beb0817225cd12a1931655d07f6109a3115b4d2dc2cde21e902a264030dc2ad9bd8af5ba4d442f8201b21b18fffe1d8f264ea5b7686c952227f98ea131cc123f29a657a7b32ebc41d8c739db43c559eb7ce65d0830ee}
\pessHexLine{c0ec2516fe54ba40f2fdd9e83114513dcf7f94d6d78474d17c9b548e835be8a0b40e429d29b3b63ab4ed79322cbccedc97779ba75e354e9552ff7fed33fa41c38834e286e812c90069a8ee9008ea866bcb6e1c1ffdf4142f91eedbf6f6fa25a8756bd93555b597a9bcefc195e4e968f9cf429c807cfade34f949365ee1ec0cfb76a0b50f00cf4c16e641bda4092d3b16de44f5d4caf68503a369bb6f01f42f99}
\pessHexLine{d0f1d968d1112e956396f3c4d5e19ce43dee3877daf7e6bb98c2b7fb598a71564a53a2ce0e767870cebbd044242e211a90986568bae58847e42b504b03041400000008000000210064cd2803a2050000901000003d000000757073747265616d2f5175616e74756d416c672f5072696d6974697665732f5146542f536f757263652f4c656164696e67456e74726965732e6c65616ebd57cb6e234514ddf7575c}
\pessHexLine{c4a67b706a3259b0b0645008093352662643c20684ac72f7755c527775a7aadab111ebd1b0452c918625f001b0e74ff09770ebd5ee4e3038e2114b51bbeb3ece7d9d5b7e7c909cd4cd5a89eb858134cfe0e8f0e87d78d516788ebc61705c96e00e3528d4a89658b0e4532c916b2ca095052a386e78be40386287508a1ca546e01a0ad4b912339212120c9dcf458970feece4f4c5e5294b8e5bb3a8951e77bee0}
\pessHexLine{0a79951c3c4e92aa2eda1293a46967640f44d5d4ca901c97a6ad8ecb6b76a144258c58a266afceaed865ddaa1c9320c709f1bf23db7ddd217e52d36b89d268f60937a47429e47589afda9930ec541a2550efab7a524b6d549b1b51cb9d3a0ad9479477a7c22e4a9e634526fe91ee05aaaa357c2fd573beae5bc3c2193bada8b80585fc50c54b6a9ffdc07e2685e16a7d2254de0a13c59f73b328c58c7dcc0d67}
\pessHexLine{6742b2abb6299d86c893e4f1c13bc9bb70bae2b901f445807aee3a90bad6e205c96d55e1292f78c555912457bdc3ba41e5f20164815425dc0a85f015aa1ab82ca00973a00197a8d660b82821af6b45da36b7ce98a694ba04d389cc51490d828c91c59697c145adac718b2ba76e28d1208dd8b5d0061573732079859a660bfbc9098f67d4c702d595e252cf6b55c5c64e24f9237354d3198d9b0e894ec8a5046a}
\pessHexLine{eaaea7212d5d55329a33259604973250553ce661ea41b91852096378c14d06a9aa6f096ed956f6553061cfdf832759e64aa0331827407f1411f0a6a111f6e91c4fc0359fde4ec971eff8ae312ffcf4650387a0e6a53399f6ecb19975767ad38a2510aa8c1dc164a780876c6536afbf73a6c8d8bc95c44d05ae28146a239030f9c09af22f996e73e2c3c90eb99084be2805385b27ff41e00b4ef5aa90e64d41da}
\pessHexLine{47d2a98c434cfe70f3e64d1f00c338a94cc7d1b37908d213f213a103e40b2eafb16788fc6834ac9562c92adec4e46ddefe68f3320d489ed89ca48777708d82348097b51f92bb6c673e17c6822b45650f366f7fea6c6d5eff3c8ccfa29d7a7c91ec6ae5befff62b6135349b3e342c824b951381e8889e923725f0ac6a3a391a6bb3000aa3a9b5b02919c174047843034a508215f434625f32bdaeaaa14bf77e20}
\pessHexLine{79cf9db21e0e47fd039bc9ce95b3eafdb92a53236851e0b0cc920adcebb47deafbfb2fdff78aaa6ee18b1e0237daa3d0515f2603f8cec354e2d4119e739adccdfa36e7c45049282fae4c271eed91dab53aa3d25b419b896d10a32e54f7cea7600fc32e4bb2369f5b78312b4b22d5cd373fb8464eb60de732ec1af36ef0b611bc6aa32c1b9b35715b1a46acb399b9023a2b597f38b61c611d4f865cb00c2d111a}
\pessHexLine{d0d7f17eaf45bfb1d7bc743c87d60e88ab873fb0069cdcd77e135150a164bca445e986288d6921d6c882b0eb97ce6aa7352c4c3cb7cbf300ecfe0a8b2aeec4b82929fb1451413b4198b515b246c3129bb7b4c5dd32ecb618d0160b9738bf5b6ee6c6efa969dc3215a70dbd9ada45bd86b4563c2f29da31bc744fcfeb02cb6cbb7ffc12d867077949944ba16ae996d8188275f64c12385ae3feda13c9334d03a6}
\pessHexLine{2ed88886f68687093d7b19f460c4a6eb98db613c24e441801e1f755c988af9becba7d381fdd71015c37228525f58bf9105f2926bba20b9ee0c7d9ca6f7f692b9bf8e621a866b69674e024bfbbc38d256381792bcdd7776a7fc83724d869677c14a0679df5e15b6d5c998b1b724f8d06299ada77ea05ce38f1f58877d6be0a9ccb2ae3038c51b6af7b9d97658ff6e2507482ddf5864d908fa9af695e7691fded0}
\pessHexLine{78f8f136603c17de5e0e03bf6d3d7a7343978e18cebdb1032a5defc24bf7e01511c8f63a0d867e02d2e536f2c4c8b39fa47db9a24a40b3b057fbfdb9c1ee9e0750c353d20ee1b9475fa8237f77bdf297757be81e631537afbf0d62ff0371a48ed66d54116e40d63b0a0dd78b638b3abbcf377f12f723c73331e6493fea1d0ce157c3df71f45f0d6917b8bdd02509cac2fd7bc0ef973f00504b03041400000008}
\pessHexLine{0000002100e716c72cfe030000700c000035000000757073747265616d2f5175616e74756d416c672f5072696d6974697665732f5146542f536f757263652f4d61747269782e6c65616ec5564d6fdb4610bdf3574c9143a5025aa73ef460c06814c3290c38496da9a7201056e488da82dca5f6439610e4bf77f683942859a9dc04a80e84b89c9d7df3de9b212f46d98d6ab65a944b0b837c0897af2f7f830757}
\pessHexLine{e03df286c1b8aa203c34a0d1a05e63c1b247ac901b2cc0c902358c1b9e2f112ed96ba8448ed2207003059a5c8b39450909969e2f4485707f7773fb6172cbb2b1b34ba5cd5577164c91d7d9e822cb6a55b80ab3ac7173ca07a26e94b614c7a575f5b82ad99f5ad4c28a351af6f06eca26cae91cb314c709f18f89ed6e5f927a6fd749fc374a237b4b0cb23fb845f6971496eb2d7b44417c6e4e9cf69d9b52fc8d}
\pessHexLine{d0b913f65fc3eff95639cb26a294dc3a4d6a5c8c7eca5ec107ee4b03aa1754839a5bd2b01558915184e415cce9aab750f1395626cba64b61a0e6144217915340a3d5df985ba124e44b2e4b34a064b50d59e22e508b98331d02b9aa1b67b1c8165ad5c025f0dc3a4a2523a027a50b067764531fa88c08c92bfe647c8dea89dcebc8976dd684347b479a09d42302a6c5c6e3a2882741d67496b63415cf852c0137}
\pessHexLine{98bb9071be0d67ebb9b0dad7d8e263c1b992d768a81b709fd4f4371d35d55c9a85d2756bc54c2a198be3736a101379f17c8fe076d350d7998039d5eb0bfdd9ec7839e6be1ca12c04a114d26249fd1919654008df7cc20db1839f2199b3c00551ff3608761f99ffa234cf2b92e40a3e867fef5581d557f8226985f4ff9a01fd0673556c69a1ef2b4855068bd67e1fb4d906e499ae375815fc0572388cd950ae85}
\pessHexLine{56b246692969dac3eea8024d1458ee3919c255084e477e6c29183c3892c3800fb8ce8e9e331d5bc4c705253a53b355d878e79fdeae9c58fb14a130960cb1076b182599e0cad19dd8596f678e258f5219b241dfb9ad21493c0c9af55a24489304a9b0ae39ac1636da631603df07383383ab73e559086dac779392c5ff23d381ad2222e64b88a886fbecc2f5617c82be1ff34bc87b943996da83764d8d4ac14e2e}
\pessHexLine{54551cc4d3ba7e824f7d463cae5914fd3305e086daedc848ae7f3f4bc69ad5ae82190c22e2e7acd3161f1f852a8e9d3525e760ddd8edfe4ca321547321a3af44e19d4701df1cb867bba94b3778d652843a59ea07887fc07677f47f3422f4bd93d606bfee9cfecc741876be7899bc4ae279b3230d6dfa1a6a25348176d2cb58edf26e48783c9d78bc28fc90a70fa56e64c4ef2aebdf9bbb57e5b7746d5aa27a0a}
\pessHexLine{9f14f6605674bb69759f755fd2772bdf2567918c7604a52c87536017deb1d1aab6e4ebee35486b3d7f1015ddcdac7750eaea8322aefb0d188027ae3a047e50e04278f5a9b14b3dd665a4e3e40be6d1273e615c8a2a8521c6a8af26017febcbd6bde7586c98081832eb3f24e0f7d98bed9c739963959d7d2433dbba7e46972ca3ef8c7079c1d7ce3f504b0304140000000800000021001197a80849040000e10b}
\pessHexLine{00003b000000757073747265616d2f5175616e74756d416c672f5072696d6974697665732f5146542f536f757263652f4e6f537761704d61747269782e6c65616eb556cd52233710becf53742a9731d8c3e2430e6cbc5586822c552cb0e024070a5cb2a6c14a34d22069ec782b0f907d8a3d26799abc034f9296e687b10dc46c55a65c9eb1d4fabafbfb3e69bcd38b0e74be30e26eea20e61de8bfe97f071f8b}
\pessHexLine{144f90e5090ca5843069c1a04533c334892e5022b39842a1523430cc199f22f4933720054765119885142d376242514281a3f95b21114e8e0f0e4f2f0f936858b8a93676afc905236459d4db89a24ca785c428ca8b09e181c8726d1cc531e58a6c28ef92732332e1c40c6df2f168945ceac2704c2e9017c6a0e218554b1815ff7f2dfbc09c11bfbd66c966b1843bc58c39c1ed330b7e74422647429deb79b22f}
\pessHexLine{dc05ced0d8e7d00f340d2b54ce263f304739ce7234cc69f312b85f24b169ce9724c52419314e65f9d407a4be8da29dde37d1b77020b5f7c2113529c80d5920062678ab0d56c22b264131df24d839cb69e988c609aea009e305b0342717c07db91ead8a9e6b93c294dce4713419b184d22663527cc234a2e8405e2fa7286c8aa086e96e612edcb45c5bb8bc703011c1c8813132b2779b62195a7230b669a81e2b}
\pessHexLine{b89161ca523b59ad64a4735470da94f113724f69a4b4f21d148e4dc8eb9646855664642366443e48cc3246eda42c63261dfb22171057a509e5bff780e8857e07f622a0cb6b96bc3fcb61296810e6807ecd2eef8debc316c4e2b68e19c02e3cfcf1671d4bbf880005bd5d404914ed12f600260bc22061c6dc4b592ffdfeedbbd66009e0c72c3901aeea62aebdf2bd5af74a6f4f4f2199bf07c257c525d17a5e7b}
\pessHexLine{e0c2f042b804e0d86ba1e79164139420ac57a7578b4306e2acb06d07d945962125e370f9f3f01c143ab2c7afc11e4a3b58a08b26489db23c9782e40592b7a4fcfed695ca8d95bea422c61302348b720f373a18c625b5bd0767e1e9834e517620563472ca5c2790fe945a711f6e4075aa00543361b4ca0895e62bd0e4583934b941c7bc256a79b5da0f859c78062ca50ad5d58b0813da682f79e014146c554300}
\pessHexLine{ff7ca69f3710c7d478753eec7be7ab0aa393cc88cfad12ca3f3f7a42a8b408b6a560bf7b68e877f88446c3e05d85bf6a9bb5e1005b8d9a395c956d755b322cf12f52ea4eb8c50a778376f39deb0acfeffdb12a32b8aa3bbf0e25da82732a594c1feb3465359e847326cce17d2166c469620bf38bdf9ab3e658a81a2daf872f7fd1a79c798f2ced56512326e4c397bfbb606efd7df324a5604fe40813658af0f8}
\pessHexLine{4c066270cdc0bedd651673cafe22839464da6d2a587646581d046a9a18fb6db4189339ba8dc942da478ce593ac568833c99b90f8497f6ee6524fc79253fd40706b6705ebf1f4f36c3667de7a3edaccdbfe04bc59066c4ec6d512e3c7237665e6c9a4cdb1bb5446ebe8ed34fb76ed047f81a8b8646aad8230f77af636ebe50902bf92c4afa5aa3e92da9711eaae191ad3bacd186c57bd5e5d1cdea0ffc9e376ab}
\pessHexLine{87e7880c966993b20de1ed508bd0ac7da6bd72af9f6578c7c29e1c9be6ef29bd7651a5e1eb157f55fe05504b030414000000080000002100be688f017d040000f60c00003a000000757073747265616d2f5175616e74756d416c672f5072696d6974697665732f5146542f536f757263652f50686173654d61747269782e6c65616ead57cd6edb4610bef329a6280a88a9453b3ee420c00564c36e0338895dbb}
\pessHexLine{27c32556e4505a74b94bef2e65abe80be42972e9217d82defb027d073f496777499a62a4446eeb8341eeceef37dfcc50fbe3e844552bcde70b0ba32c86c383c3577059e7788eac4a602a04f84b031a0dea25e649f4230a640673a8658e1aa615cb160887c901089ea13408cc408e26d37c46525c82a5fb820b84f3d727a76faf4e93685adb85d266d2f9826b646534de8fa252e5b5c028aaea19d9035e564a5b}
\pessHexLine{9263d2d6e554cc930bcd4b6ef9124d7279769d5ca95a6798bc6156f3879db5487c8125b33c335123cc28d95ddd3c436537d9ee7537f15ef8c9c582aa71c6324b806ed13e51742c515a937ccf2cd93851d26a2504e65e3b7957a1666460abbec6e4d8093af5e427c92dd3ab28da1f7f157d0dd7545e725f330192b918814284ca1906c156a8a3e89438d25e669def7190b1ea1794408fc089688a08c725d9ca39}
\pessHexLine{9b2bf7a09ae092c8e761b89c13a514697269acae33cb95343077e878aee103850367043f27827a27e3c2030495267a6536f15493ac4443f4c57eaecd63a37dad993485d2655bcd482a995118b5653362b441ef9de8aaf992b0018165c982cf2b8b553aa35cf42ad006464ab34c50941378e79fdea81c450c2349276f99a5275514062dbd9e51e3c83802fa1ba15c72ad644915a49bc648f25a5ad49546cb5c08}
\pessHexLine{314cbcb092c7dee5399ba13030ea4269f54042701243dfee91d706b82bec801d2d39e0a0514c4c9d658de5a99c130ccdf9925132136789ac04c0d2aa65ee008ab59c8efaa1c45da4e9465c2f3416fc61676433557bd81cbe01ce9972a32ba7b370f7f8fef77f05f56823d621bc1edac149e3741df409fcc0c50cb5ed301e5dd6336a83a61814feb7f0328ee3ae3c21dfa46b8e1121edab74ee3a2d8c8126824f}
\pessHexLine{3c13ccb315d9e1320f4dd308dc73bba0e3dfe057d40a8ebe6b5ce97bb8e965b4d72b6a1ffb94e7940ab7abcfd6f4b6318a0f16b4ba27cfa22e65736868ecc0cdd64cf6daac6986a5acaac46a6f884338bef559787686ccf8e2f9e918bcdb29936cc1e41cb79060d0708f1f3efa80f61c0b13615355a42ecc947aa729cfe3873f06dc68fcc0368ef4d8f1a2937d1627473e1adc104dbc2d965da239a2c61d60be}
\pessHexLine{61167e06e23d2adc00e621ef5378b1e16cddf39023652dd2f6a535af0be1f6d8d86fb1a216dd0e339e1afd35e65794db2fdd8adab06868fe022e51afa8cb684990269521015a37cda7491864bdf9e8b4d619481090fe17974598414fcd44c7c35ad0e0caf1e1ffda22be319f48b44e915e1cedace2853f3d6acf093bf94454ba0de76e6d24f455628fb98520057fbf6f73809fe9cbb493836fe0904e9c6f4160}
\pessHexLine{bf8cdbb1e2de0eba099709660ccf98a0e7055b76df2774bf7d85ecb2916827530553c79ac67228d6c42529e77aaae7302a6a0965303af962bbb403aa517882316e828eba1ef86f45a1f66036841b6dee8f3043fb52b3559a910f03863e9528997e39e9faaf3f69d8ce8cf713b5839c519c620537dc628a7734530aebbacccfdbe17c27815ba8fd175debd2d9fcd44af889e2a258978f50e6fedf333ee1fe0150}
\pessHexLine{4b030414000000080000002100c1e5336f1c040000830c000038000000757073747265616d2f5175616e74756d416c672f5072696d6974697665732f5146542f536f757263652f5072696d69746976652e6c65616ec596cd6ee33610c7ef7a8a59f4501b4898450e3db8f502ae911401b61be7a3a7c5c2a0a591cd82221592b2d7dbed7581defa083df7b1f2241d52942c3b763eb6056ac0804d0e67fe9cf9cd}
\pessHexLine{4827c7c958976b23e60b07bdb40fa7af4fbf83ab2ac3b7c84b062329216c5a3068d12c3163c9354ae41633a854860646254f1708a7ec354891a2b208dc428636356246564281a3fd5c4884b717e3b37737672c19556ea18d1db4b1e01679911c9f2449a1b34a629294d58cfc81284a6d1cd971e5aa6224e76cac6949a17296fdc41dfeac3394ec5c5746a049a23927e1cf3d7230d0c4884238b144cbaece6f37}
\pessHexLine{7f0f0479a1f9581b643f5222832436913cc58224d286b2ce54a9135a3d79f617251c37ebb13069251cbb462ec527ee8fb277fcd1e85b19b13eaa335a4acc260bef78b2585b9172f9b5e7afaa9970d73817d63db72c96ddac88ba97460e87b6c32527c7af926f60946584ad4755855c402c3931d966d826c9d912cd1a2ceda5d8dd024ba4a7c4bea02f4f5dc52594511cac04b966704b6817dc19f111245fd944}
\pessHexLine{64a44ce4eb9af98aa4f356842ed17047d81f51945456995073c03a784981fc1ea45a1bdaf048847650bc404b2d86dd1c105f1bbc945629e5a4727c462d66b10627298d589217eac41c4a6d45b82cfca6600044c6efd0cb85b1cedb6b95d1e23935aaea432fa314923c474bb5c5fd1f7f45ab3e0c12a08f373d85fb2f7fd78760b54083b4e3f47945fe87f0ea7d387a14cf7da03da17efdd66fcdd6c185f0b480}
\pessHexLine{c4dcd503062cdd33ece4424d5322c8d6bb3f7cffa6b354dbfa354b744c090d5feb63b854d85428967a4f39753d89324c2537548f920b033a873bcf0ed592d21d6781cf59ed203656376f6593795ae91622644f1b9e4a123a80cbf02b8c9a266fdbcddad018dabff076d09cee49bed695f31e07433a4a84a50bd8045e09b7a0e5cfc0d2edb683f81f28ce1ca977d49c98684b3a7c137400b098a5de661c8eca92}
\pessHexLine{ae5e8f0e9d4f5a621eaaec3d881ac2f4a36fe8caef6dd0db91d688229b9ca899923830b9ecf7eb8b59eaea2e1ffff11d82ff2704ef89fe506cc0cf4f814d75227a73df7d941ec08f84a6ac4782267fd4ddddb1400cb5a3a10ba1c4a2e07097bb96b0e91693d338770e31d7221baef918b6b501aaa5305af967109944a7ec42d1402d0dba90d586e4dec61ddb6e9478aecfa2ba8ed73e0c63c663235c36b73628}
\pessHexLine{e85d82ae1267dc8d9853712b7ac8d5bd79e177cfee2ab124b5ccae8b62936ed6e4ae9d2ef5a8d8d32d5fd92c6605efb72e79b4d3c991c45890a316abfb2f7feeb7ec703a6de48fdc877830f05263fde0b1ba7385695afb1d6d68d82ae3702bfffb783fd0959eeef06de0aa5b3ce49e39c3e9b909ede77952432977d97d8e5aff69641c92db4ea0cff0f4e4f83f0b1ade56bcc47f5fba7d77dc29dba305db4879}
\pessHexLine{6969f685de572e1a8fa832ff3df8f6f20f504b0304140000000800000021009bd194a19b0400007f12000039000000757073747265616d2f5175616e74756d416c672f5072696d6974697665732f5146542f536f757263652f526563757272656e63652e6c65616ed5574d72e34414deeb148f62230d8e92c982852154855442a62a939f8959a582aa2d3dc70dad6ea5bbe58c3900053b6ec111d87301ee3027}
\pessHexLine{e175ebc7b263c70ef1404d16714beffff5f7de67efee0447aa986a7e37b610a611ecefed7f0957658667c88a180e85002f34a0d1a09e601607ef50203398412933d47058b0748cb01fef81e0294a83c00c646852cd87a4c52558928fb840387b73747c7e7d1c0787a51d2b6dfa6d2c1820cb839ddd20c855560a0c82a21c923fe079a1b4253d266d991f8abbf852f39c5b3e41135f9d0ce26b55ea14e3cb31e5}
\pessHexLine{f49659cddf07b50da3ec3f9addb75c323d3d966488e65996cf0fb6992ef91d63ce2c4f57e5f3bde5223ee1f2523d50fef61d4e509b55de8f14bd9628ad89bf6396625c14a89955bad177f1041fc6a48c43cdc8e35da3625c9420d8ddf92cf81caa7a094069a935ca14418d3c24586a4b264032570350094130a0d784ae8ccb3b386519cb99ce7a90522a022dd281faad84205815eede0c3099559e8df3611917}
\pessHexLine{3066130c9c7fc372047c4f61207f940361d4e914caf816ee787f7042fde6046aab993423a5f3d8635292274338c76e83ea636d32682dea3b0ba4922ef1d2b22141df606ab9a2a6149a4fa89f54669eb3aa8c64e8c154352a2918d7102acd524105f6e1c29fdeaa0c4504a1a437e7cc4601d05fa84a4b014ea9633467cda90fd47dd88f1af1c075c58bfda91287fbf003c8a8f68372c2b592395d37c9ebd8f11b}
\pessHexLine{6951171a2d73a947d0f7ca4a56d83f63431406425fc2199b52db9aa449b7eb31bc1fd94baaeaf8bee41390ddb47b30cbb14ec627b468d156d79b55124570505bf011745a71d069c6875fffe8846844fe4cf72f6711c9c5ccea005e7b31fcfd9b6bf917f03aa276b5a6f184704bc523bdaf3df8a73de81fc0704aaff403dc500d15169225b74c7dd1d385c61f74bb16f5a0db848446d0d2d02663dac73d1f744e}
\pessHexLine{4c6b3371f0bf2591a109a56b1253b8f1c29815859826789ff0d1883e7a70a95516e73fc55cfe784c8f19a63c43a76075e93e6f97e2f470447838abc6f3d3c26c183e1fb57d38e56288da365b0dc2ab72c8890b6b4410fe5ed5b7ffc87dbdc49a1df682184f0cc5d6c7285c9ca36553308bd41d83b615008e2ee2d38b0296def4ab4e94a5234941ab618ae6a6a9425a9c9722f170eec1875f7e870adfa6cc13b7}
\pessHexLine{6b170ba61922dcd869815ea5d06e48e8e9b6f6494283d6cb08fb862e8c36f52c6ba7f6d79feb3407f5d479dde134493d3179f2e9afaaf3ebafbe69dbe5a7f56625113cb5215a1f7e19d4cb46ac1ed027b78dcbb8ad833ba28594e895676e0b2490d1ee40e24e1bbc386d38a7fb98e6f9cc671bd7790d36ca60ebf19be841b5f1660d95eafa81158929d3f4d366eaaa907617352be63fe6ea35592d6cc8a58d79}
\pessHexLine{3547db6b37d652deee3859b7b2ba6ba8cab6d781c71c240cdeaf27f515864b2e78ded8a1341d33798744688f28c7b1ff02a12d69ee02ffd43dd894e93e0e8daef4be7d167d2ebc3706372435403c4119a3d21e3ca22ceff47fa7ad36ef76ebce7f5b7540fa974cb4d1d7c435086f967b7dd4ce8b1c6d4e4c5b2b66bbe5c0cd4bd8cee307e6aff367d4ca0b178cfd8a4c82adf4e2b6c3b54fb326caccff7bc64f}
\pessHexLine{e47f00504b03041400000008000000210010e0c77402050000ef12000038000000757073747265616d2f5175616e74756d416c672f5072696d6974697665732f5146542f536f757263652f5265736f75726365732e6c65616ecd574f4f2b3710bfefa798aa97a40d8672e881964a3485b612bcf2809e501439de49e26ad75e6c6f2055cf957aeb87e8277b9fa4637bb3d96c424280c3430a4aecf9f3f3cc6fc6}
\pessHexLine{e3c383a4af8bb99193a9838ee8c2f1d1f1b7f0b14cf11279c1e02ccb206c5a3068d1cc3065c90d66c82da650aa140d9c155c4c118ed9116452a0b208dc428a5618392229a9c0d1fe58660897bff6cf3fdc9eb3e4ac74536dec49ed0bee90e7c9c16192e43a2d334c92a21c913d9079a18d2339ae5c999f6513766d642e9d9ca1651f2feed8ad2e8dc0a492e384f87d64eb9ffb98dea9d5d706d98f143ef6bb92}
\pessHexLine{8e9b795f1a514ab7a738bbceb8c01cd56ec5332174a99c5413768336a0bcd63a5be85d7137cde488fdc41d671fb863fda9d636e84a912487075f245f02add3910067e41082390b7a1cf26a5094c6fa5d8a023c6a9326c93931228a81b4c0a130fa0f144e6ab5d0e2c2953c0315ed4654a4a1ac33651064703e43334f34499bda315997a48330258afd89468316e4dea0129486401fc573b444496c46a3fa7a41}
\pessHexLine{7e249a3bc3951d6b932ff89028ad84ce8bd2f111b1d446ac4932e34686958e365c6468e1047e0bdfae748a59b72110119ec022c4ec3c2c74d843740d95ef9f093dcbbd365436bb5de2ba91337fac0cf39cc245a7c35b87c530c6b0a3c830a5a04b38c6638bdecf059595eac24902f4d7cc2b8b3a114fa736b5f0063e05de46970591beb60e4e831500390636f138c88872466719a6d7de029c5606291b0abe01}
\pessHexLine{cc68ed084e4e6134275df308f79ffefe175a1cd5e34b69dd306852cc050ef161587b1d90a2987235c12df85776a23db8df8c71d0259443326a89d91b437a6d702c9f96418d5f16a11d69dfcf52fa1dd73ffdf3df8b231c2d37621c452a939b421d05be82ce9e31efd641972a8da552d97a946e4acb7fc5ba38fd21c401ee1bf80661db96422c8a734a7215209fc3866caf9d4cdbcc5d6f4340863c4d7b64b257}
\pessHexLine{1984368f070b4fd48adaf9a11b852a7bf20b4f79ce4dba46fc5d5968e92f33b19de6d385fce7c8ef05b89ad81ec686b847b541c57cd02a9bc3bd5faaf67d5bed416341c9ac0723c22ac76382dcf321669e353e8583766a1c97d9259fa36927254493ca269dd3c26a689eef76d0a16ba2be2459c6e7ba7494a6dd29ae7134cacc3bdf94e167ad788586fc9b121c89beb75ac030a89cd6875aabb7c25ff0674d2b}
\pessHexLine{6b9951faf691177bd74a54db5e226ab5356daf932e7c5dd7bc6222cc0f70fc4ecd4d3dd7d8e2311a3d4dadf5b328f2ca56561fe96dda1b3b5b2ff6c62af36b9753af5d74beaf2eda67a3c87dddc6700f7d04c2bf58cdd5aa56380cf3fbb6de6be834e655b7231cc2f16ebeadd87fe31d693d737770e775c5dc0a43b3ec80ec0e05e5c882a5e9726dca0bd82acc9dd8ed08cb0b26bfd679beff2e9237f2fbd94e}
\pessHexLine{bfd2cb0d16f44a22d3bd806de027f603b8a311db4d0dd2c8fe44a3f672c00e933b8dbaf41e333a6f8de172397eafccd5407375f51a8b8c7918bb38390f450c6e0cd7de9da8d2fe3c5bd1d210f82305aabf8a8bd5295f3b5135bb7c6c2b23e96e22597b9b8ab7e2409f1e341912d0d547161d7be29b8e54222b7d675a7b47f9379ab73a87c6e3ebc52408b96b53e065995e89802568049fa8b85f49755a3ce912}
\pessHexLine{8196a97c0f174d5e6ca614a158926f9549ef0c6009c1b3b15b1375c13f5e1474515c959993f4e663f8e4585e9870c112e0c68b7aebb0da7878efc8643da76e6d11f5ac7abf391cbd25e2b52e474543fd2b2792a34afd678f77feff504b030414000000080000002100ff966e80ed070000cd1d000036000000757073747265616d2f5175616e74756d416c672f5072696d6974697665732f5146542f536f7572}
\pessHexLine{63652f526576657273652e6c65616ecd59cd72e4b611bef3293a950b273bc26af7e0831c39a5285a97ab64afbc522a872d150b436234b0498006414963c7d754f9ea17f02587e4b5f649d20d8020393f9a99ad55ca3a4823126874f7f775e303e6e55172aeeba591770b0b693e81d7c7af3f836fdb425c0a5e33382b4b702f1b30a211e65e142c79274ac11b5140ab0a61e0ace6f942c06b760ca5cc856a04f0}
\pessHexLine{060ad1e446ce70945460f1fd5c96022ebf3abff8e6fa822567ad5d68d39cc4b5e046f02a397a9924952eda522449ddced01ec8aad6c6e238ae6c5b9d9577eccac84a5a792f1af6ed9b1b76ad5b930bf64edc0bd30876c997bab54998c631804f33f55c1bc1fecae33016deb18b0aa32ca4a22138b341fb5a1db47e7cba73e9bf2b69b9599e4b93b7d2a2e3bc943f725a905d953c179550f650237122fb9ae746}
\pessHexLine{3707ce4f9297477f48fe086f15e29edb9697507383934509255f2241f41c9a6555096b10ce3718b2c487cd03af9b24b940ee402530850664e388a2917052a119c5292770fd8fb32bd00a2492503f20991e34d48b6523731cf32091970c6e1622a98d98cb47e0aa70669478b4e88934b0e068a590cd775a2a0ba283ab09ccc411ada20c424432210339a2590a2b421438573bc333aebec76ab05caa0688394b68}
\pessHexLine{6a915b6eb599e2b0bc6cc9068d4d2a5914487bf212b8055d14f8b9b08b29fec1026831cb6e41e070c72dc58e9f0a510bac2c952f992b08c52bd1609189211ce16348e78de1aa996b53054ae124ad2880d6f2193ad0a07fc4ca44a36940ea45ca415a3a3a4f08c72387e230efe2315f707517e2413b255ac2a2ee01a51433403f43bd1662eec0bdb6a286541b9e97a2811378eb3e7dad0b514e2055f8e41b6ef1}
\pessHexLine{93c4501ff1bf3788063e7e09af27133849007fc644eba8f325268a5564073aeb21065038f314a7a6c30819790329fdbe14731c046ec9897ff4ceb5beee995bd63dcf903016c1ecdf4d58e372dbb913161fe2131a49e823c848794fa8524a24026aa55dc66a839f72dde21f97879f218d943ee960f666c00deb52327ad5b79ebe20faca580823704ed7913033f0a6558e07839e8545534286e388a399f801321a}
\pessHexLine{68e6a5e7c3c5a3c85b0c81c0178f58dfd060b4a0f3bc3506292aa832b52a979bcbb3593656548de30765a1d4f8f4dae1f17f6286eb001172c70e1608fed3300c0c3ae5758d0c76ed344e61fd18b772f713db08cd5c077765dd9f7b3294a2aa789f88ace258468fbbf3e1a9b92927fe8d50f7d268e5563fe9e2675f292b4c4ddd8aa2ead297a63d10ddba31e0e0d0c0de04762787616731d4024396302bb3257e}
\pessHexLine{76ed03bbccae144d5829e7f6edd0c8de4b1ee81e0d5dc2753bb3cb5a30dc26f0196d16463f60b1956da5f0016d26d80bd32d0537f236c370cc32d3f3ac69cd77d46aef45806b57d47d49f65333591c187feff98459da0ae02f54d2b95677065ef94afe920651191b140dfd76e8ba7cb7c335e8af2ff350d0dc3934a8e776e64b3a56f48336c51ec51c7837687913f8f0af5f219d695291053ef3ef3efcf26ff0}
\pessHexLine{bca6f7814cfb977b74108d78836101aa927fc2f114fbdbe917c03a609eb095b919dec80b7835ed2ce1fce0168b42277569e84bc9cf4a314c560a4f8c3ccf7023eebc99c466b2b1143ffcf61f67620ace84dd60e2c36fff1d1811dc9424ab56a3460888daeb8f2301d6f294f80e451165b89f298be2021be413180f51f5383f816a60c2c684753eb0c1baa721c84bdc8f71b7f21521fc843efe77c26fceec8266}
\pessHexLine{3227a6528f277622f683afe2ed684fc0c98449ec5b586dad2bcce01ae93547881f85d14421da22e97f82258c918b9e1b5ddfdb1867368af0c50b78ef3d763edc623bcb8215f300ef25aac571f0198ac6db6e04edd403c4503cdac536b07cea8bd6f89e7202e3b441ba4fa2a86c7ba4c7e87f0ae479d9e2aa85f3e86f2e9ae870c705390fd34ee1987a9ac23fa2c483671c990e12fae9402538c8fde94a47dae4}
\pessHexLine{75d635073c132c6ec7aca8386ef807063128f62d0306bc992db31c8f6a783ea96a6c72278395fefcf917d0e0110fdebb77b723f65474023cf7cd6b6bbd93003c816b5409eaee995830f0c32d478e3f3b88fda21bb173958607b355954f9beb8dbbe0300dcae39636edb51312221194344799ac06e7d12046dd16bc7a8e327ea52b7fb2ddb303ef91fd8f3f588d62673b4a99c4d2ea9478aa5edf772891670ec5}
\pessHexLine{232792c2815e36bd24e9766dedef94a2313a93bbe4792e8ff29691c50365769fc1e341f63e46688f21ec73753c24fb26c1fd2a129e083b32b3de7e28d321c429ac6334dd807a944071de36a91b8f3ad948f4228b6f7bf64729847243a090448416dc5fe8b813e3bc2d91569d60459f50ac84f74ea1f4e542cd6c2b964e04edc672b7224145f74cc8a67181c90e8c436349d3785f72b002dc68f84ffd56b1d5cb}
\pessHexLine{dd0a75a3e967e664c7a2302f33fc615f5e66555b4e9fba23591d9fbbdb5a313d74bc5b631c0f3138eb9ad16ab0419af7ef371858bf0e1871f17404026d48fd058dbf808cd5e3ce734654ee76b2a64b7bdafe7cbb0cd7b34e7a029e13c9035e6eadb5e713ff4f93f277740ad897e6bda79ba83e781d3ae6859365de322262f9f714bf062b2bf179b85456d860c7c316413bf8200747f7a16ed88ce4baa8fe3d1f}
\pessHexLine{11f6e6c7b39c1512d884a13f5875bec4c92b4e7978afbafb12f76d80db0c51ea198dc2d5e3ecbf1dab9df273b2736b110e44a9d3b7cf2ccbf7ccfc53fa7c77cd0c6272e5b3b166fa41039511055fdff06275485f1cab5f3ea9f1974a51290e64f64cdae0c0de37591fada0b7aa8680036ec6dd41c39f36f6ffcee77f504b030414000000080000002100895d73be2d0900000f2500003d000000757073747265}
\pessHexLine{616d2f5175616e74756d416c672f5072696d6974697665732f5146542f536f757263652f526576657273652f4c61796f75742e6c65616eed5acd92db3612bef329e0da83a55a894e74d883b3932dc53bb3e5aa89d7f1b82a07974b814850038704b9003963e5015295a7f01ef690ec0bec7d1f659e248dc60f018ad248637b4f6bd74c8d08a0d1e89fafbf06f5649e3cab9bade49beb964cb229597cb1f813f9}
\pessHexLine{aecbd925a34d4a966549705011c91493372c4f9357ac6454b19c742267922c1b9a5d33b248bf2025cf98508c504572a632c9d7308b0bd2c278c14b462e9f3f3b7f71759e26cbaebdaea57aeaf722af19ad92f99324a9eabc2b599234dd1ae4115e35b56c611e156d572dcb4dfa52f28ab7fc86a9f4bb8bd7e955ddc98cf54ff72f7c564b967e03aaa797745b776d6ac7d2f30a14cdb9d05360950239b548ac00}
\pessHexLine{0a363861f7f1559f64eb5ec8df680b7b96346315132d0c08d5ca2ec3b5c993f9a3e40f6499b51d2d49ced5bb9a8b96a86eadb6aa65952275811eb900d53938f0964b06eebd6152d132495ec3502359c1df93127525592d5aca8522ec3dcdda728bab6100d6fe90d59d687f40198a14b2ae088370204c40a0684982bd87bdb755c55a094e692897a4ceb2aee1305fcb696f6b98744bdcd9d58ca81ae649383c2b}
\pessHexLine{b9aa085749c664cb0b0ed1540bd25c6f15cfe06c0a0211cfac607f88275415d4016b12d5c0106d21c6743482dae01ba3658a512668c514442e0b0d6cffb486792da950452d2bebe424a91b260878dd7b9b4c8c89a6daea73a20f5cd6b76017771a6d6b3a3cbfcf08018788ac9f12d0cdc66fce0aa26e6973c90ac84d419e9217b49d920987ac7b0f9f2e400c3c7e4216d3a9fd0893ce1242ee3efc8a93d21b5a}
\pessHexLine{ce48d9aeea62657f336246b8ba04a12030cdf90d3c5e812d0b58bf98de7df8ad3f4cd73483c368c515d86e70a631c55f195439517341e6e44bf8094eb0de926b0ac65ed71a7172981a9ce22b52576c4351ed925515c5bd5710f71007d911fbc3b6a437b430a2c9dd2fff0c0ee19ec2ceeb2d2c80849235da013ea06ea068c7f43824cb462ee546efa2d58f668d9e000615243c8436a4d61ba7c9acdffe2da1ad}
\pessHexLine{d900a6e269c3f87d85b1c30caec0402d324092aea56bf0b6621e14e6e45c67a64d6def5314a49f661c62600b5a406e03e663709a24f709a763153dad5dec1356db12f3ce1bda1fd33ebffbe55fc4d8db59df3cffa3199f92bb9fff6dc3e0f69a497dccb6bee87450a019699e3f03d853e8aa49d139779c7d3d88f52852f6c5c9745ccc7d8177481c17ef1efbe070e151ea78c2ea890fb5ddc1b6e1798c120597}
\pessHexLine{aad54afc65351d798262fefcd5d728e4801870750d5a8672e247bd2a00adab4d4d4b656546e1acfff521ad0ec534664e1fbaa14eab1263387a24e36036bbfff73fa6acf49b4cf4a28caa7699e72e40f0992e2566e5d42d4545d15cdf381fe1279758fe30c6147e92f918ce3279f579c5d2a6013bc507153438a75d64e6d92387db7d42953cc67b6240322aa52bcb88f151e243e465b5ccb19eea191a654ad642}
\pessHexLine{7650f1a347855eda69a8604baf41b11d7c70a8807a7828b6c59788698a03931e92dcde6e4f5c83999a0361e2edf6b978c70c29d086845c59c17f3cf499c9b4fdc2a629f78b27810ebba2b53c4b0d9e8bac04aa1b51280bc5bdc92c31f0f01b59d6dbfb24c3e25922e3f694934cfaad87670c8cebadef6b06986caf75ac9756ec1f605098288bd258e0ef12ba05d0b25f69e90452446ae8ea08abc05a031f5e86}
\pessHexLine{f5e6084ab13854551ebd1956fcd96eb97fbb0fd90d3e5b74f55808b8bcca108fcd386076f0cccc7648a0ad12a1df05a0314b81f042e2c404c65529134c0f58946aa34ec39d7deefb480314d2017bf5fdf225d2732999c8d80c7935e1d0fef9e8a3d59a439c93c6771fce491ab5002d30428e635dba8df9b6ce59992e83b5967e638f53e9d1301691268eae4beba20f915d19a9365020c926791458d66ab67aae}
\pessHexLine{74e1047305e41e4355af79ac5cc442ff3247f419364ba2263584b7c42c2626cdd05674bd06be6f5a81fb433906c68531c024b4b5d33aed1d97f6de292d2f34045096bae333b4cef46cd88c6d2da2c36ad540986a70e8f3d4c2121325951b9dc1885bdeefcc480df23382a7c38ccf3fff127efa0fd3e9c94c30640d8120cbd9f4c8559765d33d2b6d193ebcf0ff34ef689a37734256d627332b88f80163f278a2}
\pessHexLine{b6f4ff9e21ee72bfd378dd987a11afebb59b404f816ba71656ce31ab74c2e91cb317157d5dfe91b14611dde26d5da2f5b4cca528a6a2697eed9cd509dd99cebd9e3298fc88c0284e5d07de210308d3c6899fece082996421f6cc1a729748e0b544c9f47d858270d097169e95c46d78764dc566c0fb465499a60643267b5472e391669393148b44c0fa3cc897e0666bb8bf66182700469ce8c6160e323e2e4131}
\pessHexLine{effa3ae723cd3054ae6b00f2d7bcbf69d3b6d7614bc536ec0f8665e1d4f83b9db21e728b0db268d558848c72dcf1680908ae8fc63ef5872dc96e3eee694d028e716bb841c1cbd2b45a257828ba85c33b5653c5af6959789b6b7e72b80e2f1e52791fbdd9575c11d7503d934906e5f714d4e1e4cfc0aff1610b58e908f6b0069e5af2fa52e41de46eacfb98ea9d4b65dce22161f42c7ba4bb31a8ada77d4ac85e}
\pessHexLine{1c0dd271c48c23f48023df7df815e7cd08265e3b9278771f7efb58a81e516c0f4e3f48bd23013bd262169b42876f1f7f7bd1f85b0a1e071e092b561a6e7f62b27e3c23c3c75ac5c78e241d89e02377c53daceb447b7bb07589ae774c272075c003c0ab91173311ca7c6a5847c43bda791f05eb2391751aa60fb2f510a09f8f13379493f3a260d2be355b43afe8fc105c8b0c70c2bfcd7b98f5ffea973b8d76ae}
\pessHexLine{b6fc3b3573cc43135c6afbdb4ac5f4eb24b305466d5a35d2bf2df12ee0c2f5a15cbc30179cf55af7ccdafb08ed33b29a1990bf0238d66062da3fbd41c5aa55451b10dd0b8a2498428022cc9ff7c8b02a18daaf2f009fee29fc8e908d05902b3f4fcf6ca9b2baa7ad7e891828829731011e1e66a46ec74368687786bcb5b52b84b2a1f801a2bd0d961d5919f15565d09f8d55e0c38db0efbb3daf8d9ee0999361}
\pessHexLine{e53631147485fb5ecc3c900c3f14a5c30ef7dece7600ce833e37b897b7df050060b40e9cbbd776ee5e47918dfe0e427c5fec2ee9e678e584945d8db787c75f269f02e369867ab3fdf8a251daeebc07b11deb08e6dddf16c650b44f3be6fe5a9994376dfbbd0c7de8923620e9504c0fbb04e20c305d7f5bc65eb106977403fef7b97d328ae7c73b6470e7782ccdf246ff28271d2eb949c284f9357c1bae1f1dff}
\pessHexLine{058fdf01504b03041400000008000000210062d9c105b9040000331000003d000000757073747265616d2f5175616e74756d416c672f5072696d6974697665732f5146542f536f757263652f526576657273652f4d61747269782e6c65616ecd57cd6ee33610beeb29a6e8456a1d269bc31e02a44012246dd0ec6efeb697452ad0d2d8662b915a924ae2452f3df629f6d243fb08456f7d943c498714255b76bc}
\pessHexLine{76da06a80f864d0e67be99f9e613b5bd151da96aaac5786221ce12d8ddd97d0917758e67c82b060745017ed3804683fa1673165d6281dc600eb5cc51c341c5b309c22edb814264280d023790a3c9b41892959060697f240a84b3d3a3e3d757c72c3aa8ed4469b3d7c5826be465b4b51d45a5caeb02a3a8aa87e40f4459296dc98e4b5b9707c5989d6b510a2b6ed1b08b936b76a56a9d217bc5ad16f75130e704}
\pessHexLine{fc198e6c66dbfdddcc9c604cb0e45664861d0a7b89b7a8cdaab3478a96254a6bd8d7dc9287ab3b6ad4191f62f1a4136f2ad4dc2abde2d05b2b0a7622e4b9badb049346764894f001d85b292cd7d3f570be456ba2687bebb3e873b8268a64b455a04590dc550786c26e691f9917a05ac0d131f10dccb42c91da9781a174401820a7ed41e39b45cc3356d799154ab62ce499adc9592ecc0f4a481b555c133e2ce0}
\pessHexLine{4ee99cc12911bd43d146043ed68806ee849d78273d5c6454d696bb2011c571cb53ef232c9249e1bac33cb9252fd1d0c0e07c49c2cf13422d505f6b2ecd48e9b2e55c24950c0e873443067d4634205adc52bda1c0b2e4be0c5716ab74282455bfe136c44af3ac20f07bf0c6ff7aa5722c128825adbce63689803eb1a049bea715eab8dbda86dd24eca0bc155ac9921a46fbc11b3b951675a5b14931813d6face4}
\pessHexLine{a18fedd968206e21b5c7c0b581022530ef75df9f05783fb28e992d31210e0b6738b2b393edeaa597ac7639b880dea15462aa7b66b0e78239135fd9b46a0771a168bda4f7e7d1265d2ee962031a46e0b9c691b80f0e535e55c534fd11eda73a91a9da5777d68fa172da9ad35ab3f7f0cbafd0b40562cfa6b657bbf03dc87fd2ab78b1593df8731d6b000440bdce25cc67f71d66b3f2bf26def2427cc09c96a98b}
\pessHexLine{cca77ee9aa7851d3dc90c704da0cbe11c510b56d2c21ee0c928e131bf9eb357f26563eb190ce421a0d82e4931028c2704aae893941421a174e0568f927f8805ac1fe5721fa8493ee6059d9a92bfd86b5dd79b4aeb00f2fbaf0cd47dfc1bbbed3c102df1c9ab45ccfdf41e7132008753b71aceeff4f35fab14949596fa219109fe560e93459a52d213af351e16b65ea2c0bf5139385a249bcb74fa859dcb8f912}
\pessHexLine{5e242baa3797e1068af4f0f137ef71e0c68f153655a3d4c14d496a83ff878fbff7437c31176231486f0bd6cd55ec83e22341937ec83e1f6a395245be2ab26b529f1ddef733b1a3ac8b7976b8762e93838c3a720c88038355cfab3eb80ecee320171e195d0427b8f3148c1a859e097fa8ce93547a5e9f9f4983879d78cd88f2bf945c2fb501eaa15fea24b503b65e5a1d5d66290fd63e41d7127759ff537c7fb3}
\pessHexLine{aefd4fbb2afd9b0bd1dafe765d5812d7d139dd3317cbeed7e4aca0be5670550fedb4424683486b4e5d556de9f6488f32fa8e82ec869b301dcd941ceb033d8678544b30d65d69563385d43bd8345e43593699ad4dae55b24199b430a90a63b4ff19ccc7ebda138e5545eee312b2e9e3de0af3879ffffceb8fe60c3dcf97a6a5d9a0ac9a27a49b84e0f106b80d59d386a197280eef1661cfa434e4bfb4e325106a}
\pessHexLine{23e438b49a59f762115c33f7fe14452873fff584b791bf01504b0304140000000800000021006e037f3d3e050000b50f00003a000000757073747265616d2f5175616e74756d416c672f5072696d6974697665732f5146542f536f757263652f5461696c456e74726965732e6c65616ee557cd6e1c4510becf5314e2b213ec8ee303879536c8181b2c257142cc0514ad7a7b6a771bcd74afbb7b6c2fe28c7246}
\pessHexLine{1c91728517803b6f829f84aaee9ed959db2141905cf0c11a77d7ef57555fb5efef168776b5767ab10c305225ecefed7f0ccfda0a1fa15c0938a86b88971e1c7a74175889e24bac517aaca035153a385849b544d8177b506b85c623480f157ae5f48ca4b48140f7735d233c3a393c7af2fc4814076d585ae7c7bd2f3843d914bbf78ba2b1555b6351acda19d903ddacac0b24274d689b837a219e3adde8a02fd0}
\pessHexLine{8b67c767e2b96d9dc222cb498af8bf91edff7c8df8a175283e2520c4574607e9d687daa95607f1b4960a1b34411c99e034fa371a7824d7b60d22df89e704b00ada9a4ef1b10ccb5acfc467324871ac8d386b5775d4d5aa28eeef7e507c0847575205682479bc024c8ec1ce23f60e55eb3ca50246724640f94190ba2e8a33bae62f683dc9b3b0a5826b236bf0ad52e8bd75b0b25e733c5ec009b582b20db90f24}
\pessHexLine{ba42270309906b5f582eb4a5f22b6b5d4526025994a68255ee9d649f9a872e1770dece74d8a1f650751b0f945da243433e456c04231bf4d45c38042d7f1e532135ba33278d9f5bd774952d8c351c5e1be48cfacd671c0b8ad470d67d51615447d04b6a34a72f28560aac696404639a32e41ac2c8c0189ec850c2c8d94b0ab26e1b3ecafa7cff113c28cb580d5fc2b800fab9754b1050495438ec2d47f9281c15}
\pessHexLine{a8ac1e83688dbe100dcdc3f5ab5fb8d25c841de8bea6da7ccb297125af5ffd5a028734c946de97cf0cc1f50f3f45f77b30e98ef6603c81d99a1c2c25897f87ce9eb6c1eb0a1930ba65a37d7c70fdf265f16f22f9f3b79f7b87009e86853e14b56970ada2b6a4bffef89d1a2c380b9e9a298a619c13925ab8e3d6c473f6b6b7330c97acdfa93c6f0d5e053aadf02a1ec43cb5ff9a5429bb782e2e687626032c7a}
\pessHexLine{39db6131819c6f834dea35d1acb2f6caf154854ed129c98319efe052872507dbcde30e908119ba142eff24e9ee9e869a078bf14b176c204b7e1ff385c94370f3ba3f639837ea93877daf74c01dcb9a080b6bddc0a8cb6734c8868a47b9b8811e6c473c90e56ac3748703e0729651492da55960ecac219cb9c3faa328eb2ee19b04fe8b416d63b588157781999801d8e6c04b622766212624a226a53dd6eb2d6a}
\pessHexLine{da1018edb8605bda6f9500e2a4bc9312539ccf43629d69e48c44bd53a6de3561e3a4aac9c1184ee3d7635b615d6ed824b1c4cc566b3ad85e2090c9ed73f22f1ad683ce5a37e22683f556949424d15c68674de4b47167509c98808e400892abd3b3d78833a2ad44ebbd736d80832d45bf617a73898572143d19b1f49dc2231aa2dccfdc7c7d9db9f56ede6e553d09dcdbd0979edf26202aa3810780d4a5b057f6}
\pessHexLine{33a86ae96959c6be89b3b8e2255df1fd8ded1d2f0e422ee700f15bf016b9b7df485429a9699eb5320239c4840c399c6b43931479e9c02d924abf5ffb1639ed4eee20fb85f654cc6e687bdd4d71ca9c752902ef4df8643af07c03864e9d90c81dfd0e80787d930c821e069bc9e11d371737d6ff6081df18950930c2b3f534ad8ab818c7b7062cadc548bc01a7783ead711e32610c9f4d66ab84b411a2c192de7b}
\pessHexLine{03353e7a71cb62fe6f846b85e72db3ffc314cd9bbd248572e326d94a7ee24a38311dcbefd2f3333e4fe3f377f066dd89bb2013445c169a167045fe74a03d41ffe1d054697a07f72fe5d4896fbb21f885f23e17c417946fc6287ea657d87e7ad09ea5e4f9327ea64b7eddfd98c5defdfa18c5070aa3d2459b031b5c75ef9b4d1a9ba0cbb7d83a77a47aafdb20d1dc6468fb355b24bd2ffe76ef6fe134d98e611b}
\pessHexLine{0be2c16951a0a9e2af7ff03fce5f504b030414000000080000002100e1f22c8bdc030000050b000033000000757073747265616d2f5175616e74756d416c672f5574696c2f426f6f6c2f4469727479436f6e6a756e6374696f6e2e6c65616ead96cd6edc3610c7ef7a8a290a04bb80570e7ce8c1ad0d381b032de016fdf0cdd82cb8d268c5804baa2465678b9cfb00b9e4986bf21c7d133f496728eac32bb97b}
\pessHexLine{680cd8eb1d91f3f1fb0f873a5d244b53edaddc961e66d91cce5e9e7d07bfd539dea0a852b8520ac24307161dda7bccd3e47754281ce650eb1c2d5c55222b11ced297a06486da21080739baccca0dad921a3c3d2fa442b8f96979fdcb1fd7697255fbd25877dec5825b14bb64719a243b93d70a9344ee2a633dfc2c7ca9e4267d2dbc486fa4f3e92be1649624a78b6f926f612974864a092f0dc7b1a6de9620e0}
\pessHexLine{953194a486cce8b7b5cec2d3ac145227c935a50b9590165c5d554aa2a3f51645be305aed7987b74681d039fd82b01be9adb07baa23333ba9b7e085dda207b2a7c9b2147a1b8c54a2d4d24ba1c021955d595389adf0e41edf89cc93eb363d5e3b4ccc146c4a626477428e72ac90fe68de468ff11ec719a470fb6088aba69071afa2c08592954bc8a1c5c2588a14088120295baf1942a06558abae40fa74699040}
\pessHexLine{8b1d3a921503c7f4b5b47ebfec1366f60bb8a52a94701eee85aa91ebcdeb8ce26ff604e0cf9a726716ef8c85baca038707e9cb29a0213050e01c0b6a3712056116209e8704e6f4c9cac38cbfc13f1fa3f5f1ef0fe1bf04e03ddcade0e232a00f5f6791c8491786bc9c73177b5ed746e97278f3a6db022f5e043ff37958de57dbeacb35e5b2288830a31c28dd2a5c59cca4c3a0398e9baba956e16e2762266bf2}
\pessHexLine{b996baaaa948ee4d375df23c721944ef1051d9f0941ed5d42f9c43e3f722ac0398c5a54db38647cc60e09930047bcaadf32bc99b16ce530ae717a43179a12ead9b066eb66f51a3154afec53c0fd364ed83305aaa20141d6fb86b72588507c4c635e73288d479ff715f19a2e824e57e1993371b4f67191e3f7d1ec9fcf8e90b67c88ee2e252dc63ec41a2f5ace453cca8da96576076ac5f0eac434f1db6e627a3}
\pessHexLine{09eafa23f0c3f797d1d46eef2d21affeeb002a1b6da1a2d38c67111e6ded67ea6c4e06aca333fb00770db39329295671599031b476d4f224b42db7cc9a055d0d35e80e0a1fecd933a0f82be7f2b4eb9ecaf0b449878ec63ba7c18f291f606d8c237707c899525fd5aa1f159e26f3a0dc3022db180dafcd3ede033ba2e6b1cb6870314c4f8956dfff332666c7e704194713a297e1f89ce8b033a3c321c76d1109}
\pessHexLine{8fa6d0a42493313a311aec84fcf01a240177863a8f77f5174f78116835e17bde621827ac07bdb7484bdba765e01c305f37f7efba09f19f4234b40fc5e06b7319f58e6f1307facca299cfee71ad88cec06598435dbf4fccf9d1f24ed541d4a3f0475ebeaae0bd715af7a43fcb439afdb6584ad722f4e2f3ccdbccbf504b0304140000000800000021003b9954e51b0f0000535000003200000075707374726561}
\pessHexLine{6d2f5175616e74756d416c672f5574696c2f436c6173736963616c2f41726974686d657469632e6c65616ee55cc96e1cc719bef753541008e088e448d6c107460442cb322040b6655b89800893514f77cdb0815e46bd90a2055f83e49ebb73081007c83d773f8a9e24ff52d55dd55dbdcc90132b080fd2b0bb967ffdfe65aaf8e0d47b926d6ff26873598aa360261e3d7cf4a9f8a60ae573e96fe7e2228e05bd}
\pessHexLine{2c442e0b995fc970ee7d2b63e9173214551aca5c5c6cfde0528a47f387228e02991652f885086511e4d10a4645a928e1fd3a8aa578feecc9d3afbe7b3af72eaaf232cb8bb37a2ff152fa8977fac0f3922cac62e97951b2cdf21206f869592517f166fe2c8d4a6f5bad601bd17dfbbb328ae75ff9e5fc8be89d0c5f456179a9d7f0818d9191de83d35f79bf162faa1c4985c7a7d7f85c04b15f1451e0c7c2cfa3}
\pessHexLine{f23291651478decbcba8106f79c5d3752ea560aa81ed7594ca82384e7cf817fea1d951baad809034145955e2c7c0cff348e6855867b9b7ceaa1c245c15fe2ab6f76f7615d956e6b05a961673215e657958d014e9bdb17999e3bb37bf411aa25cac32501311944bd84a8a958cb37423ca8c882c6fb652e448690ebffba0abcc837fe5bb52e629d05d44df4b144294cc3def220c232480f828aa5599fb01fd9ecb}
\pessHexLine{b2ca53b5639c5d8b6b200196da485af81a78a0dd822c073bda666918a51b0f45702332a431cf61d22a2a81b32f2ad05652c565b4054513c302b86499165522b2357d2471001d24a762ee7d1e5d4585262e07c147649e97fe1518a4d8e659b63ea51d616ba1ac485ef971e597597e228a0c467d2ff34c84b8102825f0d3342b415ea2cca55f8229835dfb02a644b84101248a04a41adfc098c0071a45ea831cfc}
\pessHexLine{f834ad9215ec1d6a92a2c22bb392cc4080b5a773b2f44292f43c2ff513908a1f48c34a8d874fb40dc2e38ceca1f0d0604fc54b14c9a59f939b957994c2306d596858200bf0d222daa430c2342bd4cf5c00114a10fe6a95cb2bb22a71c443ce0498d54c9c9d0b8779b1d41b22b659019671554b80fda1420bdd2272a428be15283b956c1b349f28f8ed6bf90ea6cb85560af8503dbd450bfe071479423c127fd4}
\pessHexLine{34c432497ce68e08fc92e72e61d1cefc87e271bdb67a750e74c182f21dd832b15a5e6730f79ae61b6c3ef1d32c452d80becbbc4ac134d1b034c34ae5e056c8a353d6c818fef2f51ad950a4a105ca86c046b8cce7871f7fe211f76cba4f885478b4042be411476e11d0f0d9871fffe981a80b40c485684bec95266a092bb909035204bca9a937c6cce638eb5c38e9642ef275cc427c7a25c1e5c9027838e0a80a}
\pessHexLine{10ac0070e90dc228c04f12a56c34515918f6e2221e84b0d4dbbe3754fe03936cc95533436a41cafb2ca24ad7591cea97b589d0bca8785e9a7e0bc8f804b14579c4752624848758598082aa825d528328a1222112f15580510525c69f67142b6cd3bd46fc061ab4c3c5725de2523265db12fcc464d418cd01de1ace8facf100970058808e9fcb200a31143d7ddbb8780deb88af84c53014a21571700a518df1db}
\pessHexLine{e2e46b8e7523acc0c26f68c41b5ca2d0000f58af5983110ece5e5d4a15b75ac116a3847c1748c9814f87dcda1105130d6b7e9665f100df6cae35b492ef534025c0c535c17e392098aa55b89666314c053b82d0105ee49b2a011c2c1684033ca965ab4b5ef34c59803657f122cfb6ec482ff34a32695f9a0cfb4120b7a59f8225423ce29839646b4801cfe9f88b93842325c133ad5107693c640eba22af3ad60f}
\pessHexLine{78d73243d4b8df72b573f244c1b29ca305abb9fc806c949e7cf8f33f68a8b9663d3b44b501fed96b7ff8cbdf47d79db12c3b599f2d37ca873019894a87b5a32c318f9824485b80b52b90819f8b36bc1e8dd35f9bf2f9edc4c0a8ea2b1863435c32184fe2cb73a8b10daca0c48e621fbbc20504bd7e7c6f3639a14dc746d25e8ef057f3ea74c5012e79bc1a80e496081f7edc4065078cd6086b10e73035d0b605}
\pessHexLine{afb409b5088219c8469855580dec2dfe6387b01f755c5047bb3cf031c9765a40a4f6421dfef8136ef02d3e3fe120429f51c0e09e89dcf85e0f3f2914157d51fa765cb5b2c563f1c9ace60b55ee8bd76ac889c0ccaea88240255055bc0cb2245940898125096ed8a307dab6d788100196e8c6d3193b22d4a001b31a3635a68dbbfe40a6354423c3c59e54de19ee1ac4f6087267f0718ad3092ffd88d15ec34d5d}
\pessHexLine{c01fdf2e21cf91cb68bdbea538b19c90e2c39ffeaae4babb3c2d6b17af718f454fe6c67b02f240a6106429e76a942555a94e6ddaf8e502299284b9c42d3575ec10cd6db3062d95e0126dc9dbd3af8ed57630f916163fd3ccd4ab893dd98261ab9b25c3b5ce6377270856f9f9dfdc1d011510862bf54c12ed696bcbbe220a7f68133023b5c9f930c2f21c8e24f829bf16af75ad0b3e57542b7457e6bca982e14d}
\pessHexLine{b6c65a5833b3a0c9ec0fc6589c0edb83f820598e799585218b86cce9b270820cfee086c01e109666e572a36a2517574cbbdebc43fbc20d44bba4f0cc8f9ec1434c8fab33af7e0fa78127ce7842af28c9820ad3a8869b0af9bb6af519b5f92694c8666b91b20e6e10ee512627515a4d2b9179cfcb5b14c8d7b9bfdd027af615caccc4212a65bd7308b1086680654f2f9c4d59338505a5a9caa4d542aa433b5830}
\pessHexLine{6323afd44907f33387272deb7c4f4ad0c235aba11f18a099667237fc78ce63f133d4a1351df45efda687f0afdad4699f73bd938e04849af8aafe850634afc040f5675eafdbbe9adc0f3064fbd1b404867ceb106d810e7aaa125e6d3b25c237487bdcee32b4fa02b541e840dda948dd0d0074ae40f777eb966eddbbf6a9b53dec6c28bbe6d1c46640ddce8ed6628c54dc3c755744b6f04e1da15ec68574cded8e}
\pessHexLine{7537443a5663f6441cc076c8a68821650e5d063eeda47946aa4207a6ff87a647c3ecdd773d0a19cb00bfe7511e726a28aae54ad8f52f613c5a3db7fc8d12a3a1b15900b3a3e9b4b62da4373b554d0fb7094cee7a50e2a83678a1bf08832d06be8f3173f83aa68d992ca7a994166629449ed70d9f27204f898924453d5e91b3489d48eb0497567b2e9f732ad4e9b3762b073b9b9575365b36f1518c10c531b84b}
\pessHexLine{55af71de5937a56b0a764dd87ddfaefeba4b585f165af9fb519fe92a9c1ae657d9c19e2cef1efa3a3d98aefc3faa268c535c77d186a945a7fb30e3b178b0dfb202a90597986d25c2dfe452168c22c06794fa90409a9195b8f6bbb962af4a80610258ccbf0fd66c1cc9285ccd4785a850d776895efc8f622deda6c2d9685b604466832d92a6ddc116658228d3ec687598842d0e0ef1b47443d78838f6659f9b30}
\pessHexLine{905896b711f5b9d1643b1aa36cd6597040333bc4387205e4c46ce77494d892685fdbb63922d5e9dbb6bab5136064bfb66d470b0e10ddb99e73e29296ffaddc5679c145b549f8f851db9e065de278ac9fd900930d3f03f9b8397d6708b36d11541df4b58b7757cb041f33f9e71f07d29bd6af7fd8eced374b88b51d531870d909f1e8ace1e5087d0c7bbcd8eb4527ebdac26c5edc24c91035c386d92b81d864bf}
\pessHexLine{0fca0f8fd507378fc39bc314dc9ea47414ed2fad6f370c1fa47d3f00f5aa7fef2e3bec0ebed1ad6f5af85f56311ecee508f52c0de51686823f4144c463c2a1ddc45fc3509de35aa779dd6d7cd433811febedd5e8e1b73544b92c7774f6eb953a07e0ac29567fbfd973a4c9cf95df3607472189aa63cdc98a0e2b5a67927b3afcbb308a323c1155aacf9b867a67c5833ea3c9e7769b958f8db5677777becda1c7}
\pessHexLine{492ded7e9655cfbfd5e5768dbf55d37bd816adb6f728ad1348e581ede6f83857aa8b4d5a55fd8b1608de1fe8d7b6cecc8352f8883f323f64a24daff62e781fe6b7b67065b9667bb7d77e5d29c1fdde7e6ec228657773ef86b3e17e6f33497f2b21068a20938eff5afb57cb66aa5f4ed3f7786bb8b13eb3d10fd812fb39a847a659b5a186897112dc443a9b7a2c7896ea3535860fa7ddfb43a7cd7aecd5ea8558}
\pessHexLine{e7ce203f59d8ddc32a26e5c17f540daa9ad020020f9a5b34f0c973b75a299eb367dda54cacd46817709a7200e7fe506fa957c43d6765eebbbefaeae9d5f65993eed53a447bf760d223da494636bd894a0b3b39bad3b0076fc7125487a5aa73959875d6096693737e1e5d7d2b1346920bbc648377e00027eac6888f91ae9b8aaa4b5ccd99ff4ec259afc57ca80983e9188e31ae5034d4a80ccc5eb235b1c05b66}
\pessHexLine{d79751c057e1d46527c2cea8bc01b8936144778a72f9b68a72bcf096e1e5b3344bf15a9ada53f3a57634a91ec8f3bea9b23202f1b4eec645faca1e5ecac3cb68574d27962ed5b933d83d24f75613a032664391751e229a5163f26cb3d0a8db58ad19b49bb05ea86b68cde53d15e10849c0c28039ded5bcdca62980d1a6c68c2c78546c4e4f1b98e53a68a1deabeec1dfc443cf83d49e53e2c35050cb4f1c1989}
\pessHexLine{c0ac7d8d8ade1199501d2f354d2cf1efe073e88386b4013c6874d7a4f4273037882bbc3aeaf4a00d384f379fbf7b9eddd9fd643d99d952ebf88a66df8a65a646ebf32fb57cac76374fa829719d90b1273eeeee71587bd94b768685d9f185d7e9989a1ad4636c2f9c378143f7ed617541182b45bcf52d4dbc8665d0db29002135aadcaaef14c327c209ca6d4b1304610fafd903bf27ac62bc339f09bc700ce422}
\pessHexLine{18ab1d42bff4e7423cc9d202e2028738bacccd48a3e8f71a42055e9de4db5fd67de609e53a578107408923557158b582ce81c68da00e274d80300bc74e98a8b34cdb151e74ad7d66c70973552b5af4ae79cfb5a6cab442ca5dec42f41010ecf5f97e9346b6166817a826c634936ce22616a9f54ed32a55b507d5aa96d4c850f85bfd83c9cc82e2fa6bff4e0865de9fadd773e3b08422530da6af6aa612fa7e32}
\pessHexLine{a1ba1bfcfb7eef79e80271a6186b1ea08bbe22904bc28266b5161ff8b66606bf503858d2c2e3d5a33f2051670e06cec54384fe9fffd5ea2e98c72ee8cd8930965a8c71c5a141fec28ced15054114aee857cb04bbb899d00cd685efd1b082792983e859bdc4fc93769f412d45c55b0dc507891763566f5496864dcfec0c6a282d7ae0749abe6ec5781c319a162dce76a4a2b763c1f4d0f75c307c19cba53a40d9}
\pessHexLine{5db64bdebc84f853e85584f9b72246607c361bb28226767e5466303d3dbe770b3bb8376c07960476a4618a15a83ffee15af1c8119d0cf92873986a0b6a95593bb1210b60143a607a7337583021159a664c7ba74763648ee54ba3e4510e85150ecbeaadbbe7d33e3dd47462547bc368b8db9e6e9c19fa68d5ec2c9a9b4302d3e0c2e9526653df15074fdcb8b868aea0f7dd37d7888ea717f066e32444f7bc0130}
\pessHexLine{a62f453e5e3c7e3c80b96df15a82b421713fec7309ee80cda27199f5b6cc4daa6b7c699e9df4ba677bf689ba14d16329ede1f52110dd7ba75f5c7f840c9f1b7fb10c7ff7fe03504b0304140000000800000021005dc6f14c191900006566000025000000757073747265616d2f5175616e74756d416c672f5574696c2f436f6d706c65782e6c65616eed3d4d6f234776f7fe1515e4b04d0d4989f47883d558bb}
\pessHexLine{50c6de8580d959afc77b1ad064ab59147ba7d9ddec6e4a1c8d0c4c9c85e1dc72490e010cef214836402ef1613c417c9a1f20ff07fd92bcf7eaa3abfa8ba424233e64e09d697657bd7af5bedfab8fddef398fe3e4651a9ccd73e6fa1d363c18fe9cfd7e35e54fb897f4d9711832fa98b194673c3de7d3bef3090fb997f1295b45539eb2e3c4f3e79c0dfb072c0c7c1e659c79199bf2cc4f83536815442c87efb3}
\pessHexLine{20e4ecc9c9e38f9e3efba8ef1caff2799c66877a2cf629f7164e6fdf7116f1741572c70916499ce6d0c08bf2d5e2383ceb9f4441ae5effd6cbe76170da3f8ebcf0651664fd6709f7032ffcf52af2f3208eb2fee37891847cdd7f129f6ddfe953986d1cc50b9ea781dfffdb18a69835f67e1c47e730000199057e01e5439e06e78eb3dffb2be7af99c483f17512473cca613ce64548bd20eff941ea035de63c4c}
\pessHexLine{8094215f2c8076ee52ccb9374b39ef38ce6f7804007d164cb17b1ef08cad90fea72f89b2bf7ff63190fb9c8771b280065d36f3fc3c4ea141bcca591663a397ccf7d2f4258b6267ca130e8c8bfc972c16ac91c3b159ea2df8459cbe60ee9997f3accbb21cffed1cb2640e1cef09c02cf3bdd04b3367c23f7bf5eebf821fbefc7cd225409920273bf7c21520a9bebfde1f628be2e743d521e55ed8cb60fc94f7d2}
\pessHexLine{3806ee8a29be64939baffec51df4d6efbeedbcfb961d317a845e41f4470e543ec736f18c4d7276f3e5bf31801ce49f4f704213f7a0cb7e78dd81b6486518c579f60777d8d937e99d7838d51ca87ae911cb983b59acc2b11f477f1cf3e5388ad3c5385b12d2eb20cbb331f61e439349d751af10797a6f34f3e36c9c0591f106d80e9000e8a4d3779c4fe71cf523e56c95643940580063a26930453ab31910574a}
\pessHexLine{d92360553e0fa233900d688d8c253c27bf819693fdc9c7ab943f43ee4cfaa4351927d9739c082696814a7243731c27069e2b4944c1ec217e891b5cbfed0071016b76fd963d600103e4e17142a8e004d9047e75d94590cf05b788b75336813efb38d33e83e1497051c2c7f1ec13240b12f384b900f490ddfce9eb0e3b7418fc513a092de9e39e7e7302785013c65c84d0973861f72f3a809a782bd0536f8deeec}
\pessHexLine{f008f40120a417ecb9318cc0a4ab1b4afc007ae51dc01e39722a4210a03b4ce2872fed498052a49f00673e02f10234986bcd0a5a9bb32aa665b5ea55db9913b8f9f21fcdf6249723f806ff9ea56c004f1918a50ab2113fdb1de12a2a0d38979add0161222c71a605ebd6b1f73692134c462b86de740a16623aa5e141077d1e76ad06973c8d4726c684a7c67a13c63528edb5cf692b8c1109c4ba0563d4eedfae}
\pessHexLine{c23c48c2976840f28bd872368623ca58b63acd5330eb195aca40ea3c59fb4c7a6e47b5efb34fe701bccd84ad2727c0bcf08c9fa69e7648c251a4fc0c8c1f78b4332e7d290cb4c8c85624e01bc16e319bb080e4380988ba8ac2c52be67aec94bd68a5f6108849262209e0e914fef7a253921929d4a5ae76470f3bd6dba5965e2e20d863a79d9a513770d4569214f82518780c0113f0cce296202e4bd2f80ca2b1}
\pessHexLine{0ccc3d32c333886c7e12cedd31397f0add0d7b0d2c19a75e74c64be41e475e2eec26fa42846e5a7277414fffa4f8e0fe3a80982fef1324b6e8f401aca6b43b5b45c08ca35fb6504f3786e6ae7baac6d96386f7a8d87bc348dd190156f6449f212b35e3387082333908d24cf02b9d854c001fcf69805f8d1bd82cc969b33a596573d0e22cb7d8fe213fc3600ff5a38eff067b2fe65c446f6506834c38d063673e}
\pessHexLine{c38fc7800e78f03182c157008608f94a71e273f64a72ff73c1fb398d78b80b71c1ccfd744467a1be9b6ababd5e8ca46363cf8910d2f83e0e63b48610422d288ef2b6d3658ab1a238024d3e8716f7a3b9639f90d9c4c6684726defcc39f7f4a6cdc49b71760aa01f7fd02c51dba53d7db0b0b5f83af25833dc68e7cc990f40b21377f3018ee437a0c39628269e129a6a12a8f9eac01a193095a9273911458c960}
\pessHexLine{18835f768470a100ae422f330487129b729c0ea89ca2ae8f615c776d7bd99bd7ff6c51675d2107b40071f85776b5bed284419df0d87391522d165d415031f872ec9d6623401a8d5e11ef6bcc4488a562721bb323b6ee749a8815c61715629d00ba6b93585d4c4e83292307c9311889fc20017d0c228857e09b412c64e63438570c05b4018f712ba242cfd64acddc393e2265904252aab4da0cd97ef16e4f3593}
\pessHexLine{6259267c91e9c08c34e115c1e7de390751428b73b8138023ad0528f7573ac9026aefb361a760a99d59b5126124b20e0cf8452f426ca4d15ccfbd704674c1312cdae08bd2904876e00204ebf000ce2981c4d03d7d2944395aa121730f94d07e00388be1a33088bc144dea73091b7b1648e0246120fa667017ffc14f0249f4d85ee837b2cba69e5b6d4213ec1833bad39c64a4800f63a2da469e1974d8456dee64}
\pessHexLine{6336a84d9de5f9f1d4a6de5e35d829cb2add42fbb58d02f1e9a838bef0e82a0c301dbb95206138ef63f3380c35b99d9483854a91e6ac305782fa53c8b23011ec332b3753f5c32052c5be5c30dbe1591e2c30ba5cc90845f0fb92e7dec496810cdae7bd0f9f7ccc3c59ef749e7f347c0f44365d07e7bdf3f7fb395f1fbefff017bdf7ffe617a3b28bd9c22b86666c89549451c9532f575149315d9086ebb7421c}
\pessHexLine{0624e4aac55cc49f07a025d8c2705b3f4254829f7458227ee8a8a9149b48af286120ce045ce268596d2f3dc3f995e30edb2e566d225051d80f7c90e348730222073975ad45115893ede8d4f732ac653fe4db19539030c0909ade42fb890426ac9f6927f650d2cca06555c737466ca6ca1b16dd007f54352b557e9866b59d0f06559b4cbb60c407061b4a9d4a84167f66010fa7639172a806101e89ca8fc64cd9}
\pessHexLine{30e5266c82d9725d21de06c936e889acd2e31cdd952dc41a4a8fdfd3bfcd24d99a9b16958f81524a58d008dc1209614e502acbfc025b4e46a6d3cfc192a0300b11d548ec9e0153f264cc5c2405a80c92957d60af4b080036e36036c31772b69d22da5b35077b5be5402a7237232e011a603ca5587237c014505a53ab8f1a95a82a1a97d5f22eb331a47b673008e2810140f89181a10a5264a58f3b456918b3b1}
\pessHexLine{a1049296346dc9c18bae266817930ef18a3e62b0fcc824c36e19a54cee850c4a90607b4766d87a6b5aeedfcdde16ac40c3ea3e349c9f068c7e029c03fc73f3c5ebb2d64586bbdea49b5a2505131adc6dd980022bc0d69ee5128a1563cb6a5c142fc0f3e1a2a7088e74c434fce1352e93b5d468b4cb333868a7dae5d5b13bd2b9c56351209fe65ba4ff65181d1112b36163c9f2e96a81054b208c994958752f45}
\pessHexLine{2da3504d719b5c7fd6619eb37b125eab1e5656d15cf4b2c2cb72417f6156a13adb65225bc0b8ab856b5b4e30eacc4664592975ee6dacd05a59ad39217b46cdb53943e56c172edd37150500bb91219bb74d1b45ced54e7a34149ad99b04fa711cf99eda609061edff2c38e772d58bfb905af5427c6b897b1a2fd8e460c2f2984d8e71238233794e1b1146e60a394003c33dcec238e1327f9461373e853a0f3e2e}
\pessHexLine{32e163347a22c139eed06f4806a081298f529ed707d410bfacb1e91ac1ace9f7b196595d2d3806e13d46faac0b58f87e5d4a4f8e0fe4787f06d8e8fbb4d544d48a7a0a781c6e2080d0b139b2546616882075ead34c8d7e0342745f4e6b50ca76a49ba04ce15887c3226a82496a502049be722f199a995cb092ff2ec29acef8c4f7fbbe7ad31f2a55fce62f003c9d85dd52ea73f3cd7fe047857117070fe0a552}
\pessHexLine{280ad86866fda19a474711a25a5c60eb2e11037c37be0aa2f32e2341cfb2d8178f219fe5b2600a6497d50831af3bdb5a92502fc2358830f083dc01058bc315f4104bb61070a00f43801b9c58c5ce8e099931f545d92050667e7fdc648177106e81df6193920b4f6f89ba28c955e5dd6d03d1e9dca7950e79ce64554b171b1b062eaaa3a612158a301531cb5a083fd02d10bba08a7e86b61bfda414aeb5341121}
\pessHexLine{8b5e44f175b9d600fca37487c0225b4c9f82b659fb95ab368777d43285dafcb9b516d150e578eae57d34e2eac5a233daae22be353b1b8be42d1ea75c396f71d675eefa960e9b557726b4f9ec26a75dcdbc754dc174dd85e15d2c4ccc6f8f82391373c1c275db1d7c2914d97e26c2daeeb8ac216b2fe67a968e6ec6d1acbcea813fa8835c5cc03ef88f946319e9c0bc5c435e94a2d9ce0eece1c8a936b0963436}
\pessHexLine{0519c28992560b974c2eb4b44ef0a4e45f30f821655aaee23cc0823204475e7b71db29f920c3afe82f63fa22c2bc14f7629acee4470be0ef65d57bd7f0df5c72aeaff6ded54eeddf4f89b45a5eba43a673272fba4d45b92d3231c27ebb56eddc4b65a321e776746dab2dfdbf7e6ba244b58d7b28649a2ec7ac208e1a2b8d296e41d05b134a25195169117e752c8a3205ba54fffdd1ac452562656d112b2d7f41}
\pessHexLine{1e493b69a631cf9c28ce59ca97ab20e5e200c22a0c293a5e60782c86806c2d0c382e79a1b0b46e06d8ce62fd14c2df7b316e06ec4a08fd53b354d76fc7345968acb354a906012ea6620bfae52549f8528abbdeb875fd76546bf3ee9e3edcddf4dd3dfd6296b7b763ffffb784f59650a042baade6b0b359545030a537dde8ad64ca8c1c6a297d54ce1aea1577c322f216cbc70479d7d563b3e68ead2d8a93f276}
\pessHexLine{4b5525e377691954a55244d862479de09670469f627d1e4f194d64b98e51285c6c79f07083440a165e1f072267804768e02b3c33712469ea2cbc337050ab29675ecef0d45bcec47a7538335c038a31be4209c944680f08a3c8cce2558a0fcaaa0ec4fea66215de3af262a594fbec61079731ccdf68228625e3972dd35cfa1001047f0f75b5017f123386f6ca89ee4f2e47f716d9bf4173dd4e9efd52a26c8e85}
\pessHexLine{73324dc176932949a3ea64926e649500e5ca56e31a4ed0b85701f8a2c09993792a44b6b035561df47e90af29d420d59e2d51a30c220ad616eb87c69aa09199156726e4406852c559ab9a43111a639915ef934fb3b662d79f9fcae6f1456d77ece2bad65e3d2befc603202add7e44e970575a5bbb802f4bad785aae98489795c9082f473547873093dd66febd8d14c0f9f45a68b01982941d244bcf244ca76571}
\pessHexLine{e4165482291be4297e9528e898ea574b453afa579cad9c485397b153cf7f41ab170370a178d692c5104e43db3f7d214e034ed6ece6abafd8f3dea03bb01735c0e4a1954133880e355b56b6f289aecf78de3ff17d60cc4051c7c8a60b657009055488a24824b4033fc81dca5fd8c6b05c629374c4a5768328025361090b33315ff7075d067f0f47153f57a0326a5c303a56098b3c1e1b87e774ee0afcd0949fa5}
\pessHexLine{1ccf434d57743e93414242274ee934ec10cfceb2254c2c99741defdc0b42ef14fc119eede044fdab048ba857cb2b11d94ed8f32741341ce28e8274315b453eedc21b0c873f1f590731eda3a7ec55c296826ac8117c5c0a807a1f1dbe4b404acb670513187e59f37ea917adbffa7ba60ec275db0fb87d46ba43d32d9faeb9f9e62f6e027ab3ecf4b10a0a0ad465bf1a8bc516b3928bc120b5ab6e3511cd06b20d}
\pessHexLine{7edfd34fb43969a9df2dcb3b8fa8efe191d87f740c08d0684015f95d16d1c92853a464150ce9b0a32cafe790871ae80c0d748e6a8736e4d08c2a13b99d43fe5c8eec5896360fcf87624529e3e14cc5a422b4927b86209859764acbc125176110bde41ae84b85bef8c29abc3aad87d54879ea57c02c2a995407c5086a6eac48c8d508c32b56702b494411d8da32a54df07633dba12c5f9cd66a5bc7ce965da2ad}
\pessHexLine{60062df7d1e14ccc1412e0c0a8c66f53608853dec66b3fac3fc7b85baf265f5f7bca540400ed2025160f36b543dfd8ee4469bf94e505cbdebd91849410eb18ee1ee8d8dbd8effe8e168b63f89fbd125722b077dfb100e31178d393b72480a78ac132a0d308a9e97bf243a774ecbe4c9393db51a4c25d233cda9a3c8a34a2da52ac6b6ba5702d8513166b33761d83dac6ba7955a90a5a9fa8384a8a4945c04c19}
\pessHexLine{3218d2b339a25954beecc00844db29bf0dd9ea88bf1bfbfe6f09af684ce93039c92a6bb41e17572e60844207daf1e68c2573737b4f5c9119e7c67268f5e503e3da884a4bf3a5a66da1c3c2890bd38e3b7bbc1437619ce2c63f8cd4743c6d639aabe08f6ad81430f8f2aa17c8db4e217a93a731cc539ff18c0579c6c05bac1674a4de9227f4a1544a11eb8a74a2e4524dc69d5f8a60e252c63eb507e1358bd1ef}
\pessHexLine{5dd61d9b84ae97c5c640b54d7447203ad707e3ae50aa34db16217b0fb8f4aa9723e38db55178ac66b0210eb9940a6d5f1183a764e41d32dcba2fa6c48b933134fb5d343e896349674a5ff09d383d2205b57286c4cd6b0fabaa4a0f41019807c66e42397f51acce201602e073f88f2492ea1c71041afd5c045122fb285d7302e282ff40dc3796d13f4033dac7a7b907fa02717604d14a847b9b70073f7d2b4255}
\pessHexLine{d7cdea96e58d24d754b8a8b441a164481a771788a070f4c8decc4f374f1cc2f48f60f61afad7e5ed0f9df2c6f9f1229e92f69271a2dbaa0c9357b80265efe6433de40faf9baa5d11268111a0622e26a43e5d8b11e6635c079ac779bc803c129ad0c9ed39c621570cb414fe12b0187a10be9e7961169b99c69c96728a1962a2d993f6a83c29cc55e3053ff30821d1b26301c30b320e5be8857d20e5ae23a45631}
\pessHexLine{e12c4abb05c4b560882c22a1f21435b8913f67943fe7903f1793a6aaece566220c4c221493d8488b0175886a49316825458b60dd1b3d86448f81deab111d085d442137eb08e64b7b03c6e4f2dd77977b226944f38a15195060aac718a6aae6d62ac36708c3755993bf5f92369ba6bba855997515dc9d3b0ec12281992bc7ba4d7657cd7ae12576b64c880ad7df35ae581ad5fb5db7ea594a6ff055dd5d4297e8}
\pessHexLine{6c04194f666ce24348f36222ee4a11acf4c8fa93c511be9aae238bc03753f9dfd39edcbc9b8c3676eaebecd0df479c4fc539cd27de2ac5656e6cd84bd218cb3de4b5bc505d3156adcf10c0b1e620cd6189f256ec992544e9a631f6ca9737e07ca1968ff1e70b59c7819f01add2d0643b7df871245ea75cef27541f536e566fa4c987acaf464e32ba0fe788f9d69ec6b4b4a75154d50cf0855547b792caf25dd1}
\pessHexLine{c0e8294a728066d913b8aed9de9250c4671fc9a16db388790b8f982bcb238fa1eb675d790816fdece56261d7a0523942517d2ace7fa7851c566ed432bebd3057e35c31f5722df8456dcc53a3266610248993406a7e688d583c1f358c581ead88a8d8f36c392ac75e38c648c75a2d7cd03391fd86462fd1a7d2444f6aaca4aa5a35f1d9fc4525ba464d02655b889badb8de51424e3df182d4b8a58e49153ca403}
\pessHexLine{d4a23a2b12bb77df816970936507ef24640bef05de5378e52757efbe85a0e3ca5f5e89eb0627747be0c47ff76db29c10ccaafeaa3b014be555aaa5befb4f37a1f0e1e6ab7fa792e741c7d4395fea9ca4bc0f64aaabbebaf401832d9f2aa70d2d96a2260143a9285301949f953d28ad1d16db4f548d1245e781ae537e665fc620c29f28cec71eee3448e95422cc56843f09c63d4ba56a4535d604af8ece15c71a}
\pessHexLine{53e858ad84664b55f894a88c1ae12e1be12e37c04d24dcacd1a03552a523e79c4ef9cc3134539133adaebf8aa91a21a665195be96f1b4a7d7e02f1befebe40bce726c46c5d2f15385e7f2f90c4e652ecb035188a9bbffb9f77ffddb84e25921939405dfa27c0fb02ba1fa2fba6cb21995f9cc8c001fd1ab1f59981419bbd129b74618c2edb259c28d76b6bc30b65363b028dbdba5775e1c5f5f796d3f0d15914}
\pessHexLine{0e430b6946db26ea17551ed42faa9869f546434e215635fcebb2da97da38b7ec88465f77775b644ea296f71dcb13ed3177271ad5d70bb470c88722bb2cdc58a3b8edb5515b8a207019393a32200e2a9898952413bb008268ed53c51f9121e107dbf7b9d04ee7aa436155fa11ff59c7142dd4cdc3ed355590f94ecd4ddb525f54aa1efbaead8b37dc81a8fa8895875ae4b02850fbc1a0ea03b60153a3ed91a0c2}
\pessHexLine{03467f95bb6dbb745f8b7c334c74c24aa6c8328f6c303a5c951e1ae21869420d775e9666b1d0899faac99cc9144bbf0b58f8e02b3d5c6ab12fd4a7a44035cad3f4a111afb209d849386f25d1b792ebbad059bba491f5fa1699b21cdc86d34cf75d586da00a630a9fa0cfb0345faf513d208312686e992c6db080b872dc14aacbbd4fbc216617813a04eed5c85a5fad5d84d65f6f1b5a9fb30bb51be15cc65317}
\pessHexLine{7afb087629e26f6a722435023f5dc85fcbc6403991209777098e8b42629c8ecfe8ca4d3aab201b635bf6c1a35fd647aecbd10630cbadc024eda1af35cf7b0f772b546c08718b202b550119c8b27e5e8ac84bfcee323ac30b7f99db4606942bebce1d3970f16aa9f616594a569ebfc16863e57f20dc19ccadcb0c17bfbb6b170a1481738903715842dd8e4f4ac5e43ed5007255d78f33f7faedfeb0d3c5935ee2}
\pessHexLine{b123b66865f1823be2a4005edb5ed52b793d3d7ba59504b5ea1c9f2bba62ea943a8255ec3aa3db2be48ec073d29d62e364f1e5a2b8690d93953746fa716e2c245cd4b95a99bdbc3165ee3172f3dcac539abd9592d7d68e6196c5818137181ee3898137351126bc3caa9c411788184700c58a0c469b14d6b42727d64b99a0d4a5243d6b32163db0b0fb0028502c51c8ad4ed76f5af6421dd51688afdf98f312db}
\pessHexLine{97b0103da8ee5c12d0db293b508534d5f721b24977a62b53f78c170ff085ae46d411623e348daa2c8caa9b9100bc908df7d1c2bdafaca12e9fdb4b0e8f58fd06abeb3723431e0e8430341c1f3928c87520f765d1160e225a3470ac829a7e57182fb428d76ffab447a8942a166163d1486c903992bff4ee18438a320c22086f5ccc1ba8321256d262dc4d5f96d6db8f45e75411efad867138e890f9ff3b01bf9d}
\pessHexLine{ff05504b030414000000080000002100604fe6f36f070000fc19000024000000757073747265616d2f5175616e74756d416c672f5574696c2f46696e506f772e6c65616ebd58cd6ee43612beeb292a182c206dbae5890f7b30e0643d934930c024f066721bf4b6d812d54dac24b649ca76e707582041905c8304c92db745f204b9efbe899f64ab48fd506ad9ee99c9a44f4db258acfaeaab2a5247f3e0b1dcee}
\pessHexLine{94586f0c846904c70f8fff06ffa833fe8cb36d0c674501765183e29aab4b9ec5c127bce04cf30cea2ae30aceb62cdd70388e1f4221525e690e4c43c675aac40aa5440506d773517078f6f4f1938f9f3f8983b3da6ca4d227dd59f0296765303f0a82526675c18340945ba90c0ab0cad4e559b18e9f56c204db7a85c740b3fa11339b42ace267722dd2f8c9452d2ee3f779ae0f10fb4054f123a6451a8c84de67}
\pessHexLine{86d9d5e7759a9e2b9edda20c4de22bc5e20f95acb7f1c7ccb89383a3f95bc103788ae05cc3b6a8cb95a8d6904b05092a85f018fe09559420a06ba10d571ac20be7e33c579c4741f029c2b512eb39af32c12ad832a14885cc2195e5b636cc0859b162be42eb35146cc50b0d3545c4482b22310617f50ad1ea0e9941ce5223d11b90b5215d1494e660c8152bf99554ff022d4118489952826ba82406728b76f02a}
\pessHexLine{dd05b282e443667872949cd78a3f37f43f0e82070f1013742de3b9c010a171413087c48bdc56c9cca29ec0cdbf7ff0802823f8df4fe0e10237df7dd58fc312dec6c92899050049783d831d4a7cf31fd8e1bcdd007f85eb6446663b92298d442ee41557738bc05c501ca2c6fbd631d446e2a544692dd695c8458ac622ea46a343e7a2aa10a826d07076fef40412f4ed1cdd40db1a4fc2b141ce986866651fcb6a}
\pessHexLine{ad101da2b4e6a943a5429835e60bf7681d04974c09b6c2f4f8bc441d2770f3f58f5f128de6f06892057edc4f0e80253814963b4001f4e3ef2ff835716b014d4260c0a10b2d1afeb2618593538cc408d8d828566152b41842b895574b9665b4d7821301e214c57a579691c38932668375cab1bfe268b5e2a9bce4c4f7d5cefae567141e57a706389dc70a24370761bd0f2e6a6904ed6f762166f3368908a64c60}
\pessHexLine{e609b3b38014bc2c598fc0922c5ae6da2c51a91f4c0815bbf2f16901400410008030ec61c4b593534230ace80f4a594f015544f13b31a93ea581fd77d4841b05573b54a5f2a247046d7f7d40142f99b085de1666f98aa8e82a7b73a81c8f50f9cb342a6f0156aa47c2415169a36a9b96b0e1c596ea30a52a61f789b78c19c7a062a656a8b7c2628e0ee74a96905468ec3b09f63c630ade0249b98280e01f1ee8}
\pessHexLine{2dae61fb331d66b837a91227849d4137350bb1b359371f659d87265ab09439daae971abbd2b26098a49ff748e62d8ed62a2a06dfc323298b164aea4e6e3fe4706aa70693a8e0e6db9f49459ca26aea7c11bcddc8415753502c24197b3cc5c04854d2e18c3c6920ade04a980d4e7d019f7125e1f4dd4697ba8217fdb9d69945b3a4b1bfda1d34891ac4e6a06db484a29e07b41a2deedfb96197583628431a94dc}
\pessHexLine{6fac690f990ec03df91e3b5f43878ffbe575c5af9118dd04d1b337d61ae463022f5a4536ec331b37aa8934e546655d50857403fcb3645acb74d69dd04e173c374bd45ff692fd88940c479df86232312c8f594e35806de996e0b2c516624d7741aa27acd05dc9709398a1350f3afe93b8bf027a235067e65760b77c2532b3994e0a77feb0ba60ad7249517ae9106e44335bdd952496e58d52d4b311d154d6e08a}
\pessHexLine{ebb725e686374f671c9e128e86c88a010bc7068c4887733ee9206ce3697597d1bd9ca3bb1a77a764d963bccf5311401bb08ebe0bef2d233752eda8dff9dfdf2d4d7bfb2c4d169e754d2277e2fc1a6f19a0625e88f2a1cf743ca1dd87aa8a1d762b6cf8676aed81194c3ae05266b25414dc40570e6d4719964477e96852773fccd3a8da73ba5bc7b07e90a01fb97b6834acc5c330b974cf17837280fafd89c956}
\pessHexLine{900f6b1a757edfa47ca2868d184689b15fc6de248b9ca922bb1e98da72ff00fc074578e05c373ac36b235a1345a3f4f14f2199b66f16238fe9872e0fc6037a0364a3a0b571ba2341d20dabd67c2fc5835b5c3a1886fb4088f68b4831b29ae231835b6dff13c286fc2683f16a776bd43a91e17615bd91e8d90f202fb5def5f3261b6d8500ffeed4bd804ea9b4fb77aa910bbd86a57db28d40bf0ff2c92383fb10}
\pessHexLine{9d36658c657f3729bc127518bbc357307c68f908b66040e21eaf457048d4dc267935a34e325909672e08f716e28d185f3c0777b3e629db75bd743978b11df424db7f7234d7afe6ab4e605d3ba21ee0ee4db92ce8f1d1dfa830a58ffa5bdae4a30d8f5cf28bdbaf57ee81469a86ef7eacf8ee6be289fffcef5e74773ce89cb699fbde884f0bfba4dbbb734db5eec1dd1ddb4d7fc3c3b663d591b2d8706de8f527}
\pessHexLine{6814ddb6a9a44d64c9c49e3e2346f177762c82bde746b37f06fb73be343ead1ddacbc234160bfdacd93658b496d1da62eab53ff118454e241eea3ec6097d1de0ee39dbf1a6235ef7e560921f8d132e8d5e871821f1b789d72bd2a48b12bd997ddaecc7be95f0e37837e9fd30b54e3702850dc22d2d31bcf9e5d7e6b419251e22bd6637bffce63fd44bdb00fc365dda74f6eb6edb4cee6cce6883d53ffa1af67a}
\pessHexLine{74b0317c3936d82d7f0c19cad7258345b88940df3af632fbcf658467d301ac68ba72f572a4e83a5bcf0a2adefe17672a9aff07504b0304140000000800000021005b20a8b19f0300004309000030000000757073747265616d2f5175616e74756d416c672f5574696c2f46696e506f772f42696e61727942617369732e6c65616eb555cd8edb3610bef329a6c82116606b031f7a5860837a130728b00dfab33d}
\pessHexLine{2db6022d8dec09285221297b7d2e50a0d7be40aeed13f4de47d927e990946dd9899bcda107433267383fdf7cdfe862225e99766b69b9f2302a3398be987e0d3f7415dea06c73982905d1e8c0a243bbc62a173fa242e9b0824e576861d6ca728530cd5f80a212b543900e2a74a5a5057b9106cff69a14c2cdb7afe66f7f9ae762d6f995b1ee729f0b6e51366272214463aa4ea1106db7e078404d6bac673fa97d}
\pessHexLine{d7ccd432ffd993cadf90fede6c4e9cbe937ea56891df982595f9fc7d47ebfc35d64ef476c9ed9c09242e265f8967704dcb09ea8aa4e682357984056969b7501a632b7ef5e884b88dfd58e707c7402ef6d9183e76b4d45453c9a93880cf21dcc087966b250f180a930a7589a2345a63c9f84a58f3d3583035f88d99b043c7e80df2823740ec890fe43ce9e5718542c905aa316c8891edb8b295d4cbe0158ada90}
\pessHexLine{45e0403c2ece40da5b06b90cd6565655780ef2e4710c5a36e878b43844ec3aa6ba968e5c406c02735d9a0acf63b59b3e4fc5b2e9b9639f3dc2b1a01c38db37770c8e71780ffd402bac83e73c3ac641c26843955fc125bc953ee3c7882707e9ecf1b73f20fc9b66f0f8fbaff17534855f923583cd0a2d0a60fcde741a16a17ab8bc82c70f7f72a8dcd4d701d551cd3662463fc0d5cbd0d0edc6f489d38d68cb2d}
\pessHexLine{aeb36cccc1000e970be50b9e59d19a0d148f1ffe6233e97548168712929d8b9ebb6dd3c028fae53cf39c41f31cf3902e9c661c5161ed0b0e7b6860b18d7570687ce82fc403d9b66a7b9484f43b2617ad31da1dcb018c669fbb648e178a5049115fefa39bddc05de8b1afa8d8f79accfffccd4c9465d0805eda995d2608798ce4c9e83328eecc591607181a2cf897aacf8e031f202077e3d9165751c4608f6b8f}
\pessHexLine{416a390464b48ae376a312103e3deb4b38d0e8ea65f487e3babf6c58bb81717f57b0777c1aec631820321ef2abcf33eeeb0b165e9305bee7a1f040fa4401a5fba4cbb06f54d8825225f1a76e1dafeeb06c82244b6379a7b74647fd87b53519acad49da6f7179b1407b592a6c1a7922cc827d4ec4d9cf7a88ed40a2a38f906739c7ce4627924f5763b0ecbc3818e87372cdf614e949301ab0e088adc73cf82fe6}
\pessHexLine{a615b02b25d6fde472c46754f53f69ea9ca222555e23aff04001d9ab6a4ba8aac411c38ae345ae760b3e7e9498c3806be4453f64d8676912799e029cb0a517f3e9de4edbe00bd992258da690fdc2fd58d54fdcba813db65642f007ebdc67f05f504b030414000000080000002100e73012e4fd0200008709000037000000757073747265616d2f5175616e74756d416c672f5574696c2f46696e506f772f4269}
\pessHexLine{6e61727942617369732f417070656e642e6c65616ebd564d6fdb300cbdeb5770d8254613b7c8618700d990761930a02bd62ec30e45172836e308902d4f92d31ac37ed7eefb65a3a438763aa45f6897436087e4e3e3e38394c3013b5165ad45b6b2d04b22181e0ddfc07995e229f232868994e08306341ad46b4c63768112b9c114aa22450d9392272b84617c0452245818046e20459368b1a02c5180a5f85248}
\pessHexLine{84d38f27d3b32fd3984d2abb52da8cb6bd60863c678343c672955612191379a9b4054e14ce2b5ed82a9fc82cfe6a858c3f88e2b3ba8e8f45c1757dcc8d30f76737199fb85d49b188df73cb5d28bec03563878357ec3504404894d2293d5a34a096c0cb1269d29424c884b1a80d63339a4814163312c0d2cc4a0f4a4dc4130b922f50d2fc89220dc02a3fbd22150951c24264034213bce8b661d4c6a5495cd20c}
\pessHexLine{451a446f1bf6838adc121069ee5e13595171069897b66e3363af61c17334b417ec8ad1958b061ec0ace958ae6a2312626730cbb1b05df6a5c6441894f5ee1cbe6e11f4f213c7408d25e63977334efd88d31f9558cf9d30739fffd37d7f13a95d8501c3e308ceb8fdc5803e3d9f3602da0bf486f01db6055104bd204a27da82b8b0a025dd6cc26d1d8c02f22ea9d029f43fd8c1894d9de7d073a43b99fd901345}
\pessHexLine{1ecc033aef24dcd8499a76a7f12c2218ffd3b1a5145af851379cc7b0a809d990474115a4f5e52d0d5dc57ccd65855794b7e26b84521961852a68e2bbb9c41ad731d512a74eec2044b7c186c30e0b874bc13925f5a179d934baf2c92ac78cd393be86cb86511fb6eacdc9dcf65858bfffabd67661954ff05d287c84f142c1ff735e27f2a2d6a373c36dbbc5da6bbc4e8bd0214cf38cd6dbc3a563bca77a2d203f}
\pessHexLine{ce6a7ebcc66bbb677373647be318e7317fa9c14211e9adc7da83b931a601bce18995f57eb379995c9f97f5daf35a0ac61b5339bd799a9ed0bd6ea0f790a3ab63c787192edaae7d591578b331a0db272e4581b728500efd65d0c6c2f82dbc9b47e117c9db1f9af23fbfbd8b78c7460d4c3875a032eea2dc7b2bf9afa0baef780f66b0d71da001aa83ea583346b7febedbf82f504b030414000000080000002100}
\pessHexLine{a12945a0c10200002606000035000000757073747265616d2f5175616e74756d416c672f5574696c2f46696e506f772f42696e61727942617369732f506169722e6c65616e9d544b72133110ddeb144db1b149ac245eb03024554e70aaa80a543e66953253b2a63da32a599a481a3be6001c809bb062cf01380427a1a5191b8790f0f1c696bafbbdd7dd4fdeebb1135bad9c2aca001dd985fe7eff395cd4399e}
\pessHexLine{a1a8380cb58614f4e0d0a35b60ced9256a141e73a84d8e0e86959025429fef8356128d47101e72f4d2a92965290381e233a511ce5e9f8cde5e8d381bd6a1b4ce0f365c30463167bd3dc6e636af3532a6e69575010449b8a88509f57ca80bfe2e28cd4f9539b74b7eac8c70ab63e195ffabec70890b741eff9cbcce782342a9d594bf1241c4101fd795461e29e54339615561fcfe353e163228192327343dcfd8}
\pessHexLine{5eef097b0ad47cae4cd19baa404393968abc0aca1ab03398aaa2872657c280b4d651a208b1f4dc6115ef4d01d620a5c5416ca540a585440f8429a67681a9d52094a654da65bb1234d2e69833aaa89dd0a0c514358731852aa15c4497d62cd02439a27048904b15ca546dc91844a669b346454a478b9381a7251a31474fc6c0ed016fef8b699ccf456c7094fa1bddd46a91119dcf1642d7081d0303782b42173a}
\pessHexLine{258d880e3439e8d331f5d11c0d7cfff8691d1830a04fe72e64c4d981032a8beb8bf890e02248b7cb890b0e53ddfd4ad324a59c1de8c37bba7996aad3d5e010a62b2a95a5300546a9dcce8ee3783bb3dad08c73bc6d65ae351c1eb55434b2f1d2b60237c23adf3e47d4589d51eebaaf8dde06933b5c74bbadeac7584dc4b8c3740fe47e5b84ea96704d96c81adcccd752665af83089cd5a533838a05f5fbf80a8}
\pessHexLine{2abd6aae86aed8d292a4911cbc0d0d5dbaf0f420c8ae54727d5a1b194dc5a3dfb384b31b3547599924ae2b226d6e9225a2864943ba8dd21644715bc91fd0d94962fca9368d3c2263bbff972f8ec0cdf4633e8c6fe0bf6df80f2edc18f06616ce8973edbe44b80bbf77e5c67ecd12222c4dbbddde83af6af70e4733f8189930467f270fbdd51f504b030414000000080000002100810d26c21b050000900f0000}
\pessHexLine{2f000000757073747265616d2f5175616e74756d416c672f5574696c2f46696e506f772f426974526576657273652e6c65616eb557cd6ee33610beeb29a6280ad84dac6c7ce8c1ad174dd22c506077916ed353e02ab4445b2c285211293b3ef7d427e871afed13f4debe499ea43324a5c87f89bb452e49c4190e67bef9f8717232882e74b9aac43cb7d04bfb307c35fc0a7ea833fe96b332863329c1190d54dc}
\pessHexLine{f06ac1b338fac02567866750ab8c577056b234e7308c5f8114295786033390719356628a5e428145fb4c480e6fbfbfb87cffe3651c9dd536d79519b567c1356745343889a24267b5e45154d6538c07a2287565d18f295b1767721eff64858cdf0875a59751b032ccf3533de273a158b53a674698c6fb1db3b914d3f83b6619b9d955c9e9f7a6fd9aa556a464b940444c149d0c3e8b3e071f11249b7209a694c2}
\pessHexLine{5aa1e6c05486302e7865988c22ac3ac3d5c154d80d1f23e64acc448ad93a6bb3075845382a6111e24ad8bce0787aa44b5e312bb432315ce75c54a0b16798820491716585159cfa77570bdcaf34dc791c80dff3b4a68d809873193bf8152bb8c196f20e5cb8aa55aa8bb2b66c8a6d343ca56d54ee003eb8ecb86bf2adbaed660f98bd013d030661376d63723025b03d3e31e0a9dfdef0fb521b3e81d0f58ccfe0}
\pessHexLine{6e6643ec730ad3533082f7ccf6a1e7811d01e20ebd21fc0caadf5fff84d1380278f8f8076e88f5cc0798d58a320a9e0ac6af430a0b2663cb8d4537e8a12d46c4c9b34f96fe314602780c94489bd8a54e4abd84e4e1e39f11a66f90189348f2a2601b79276de0a7f37787f43ae9610d7e6d0307e593eeaf658dfbe81bc66e0b1c52174204d315fad76aa665b69136ae574bb8a1aa4384a4ad7ef24cc5422db444}
\pessHexLine{622df8f34d73f96e55b8af6618874bd5e4ceca52ae2824558407ff42cc5c70b4a4395373de695b4066070b82e540a8b709d264451f182b6758784ec78c5ef2cc36c241b46e08d200e7b6f17b67709fd4edddcc9d383bf53b90826a3bee5e88e0e8d7504b127e876c41a6844484794ba421b5385fd33383ca60b89c0d90324e449c300c7c8f51d68a20194e24b635e10a3d3a141bc1256adc22f6cb6b3c5be6bc}
\pessHexLine{225658fd86fa32dea21cda3087fd46c9679688bd6deed29d3cdd7b79886bc0633ee02a134c751e01524c05b73d7574dabf1ddcd5d4dd8e6462a656036526fd1be29a482f87d44b7c915185ddbb6199785a5eaf98a81c645d105db709bc21fcf3fb9aa63efcf6ebe337ee3882d37e50da5e59e92c842aa8f0d3be8b3926f4635b31e5ef5f0f9faf0bade6154addaa55189665093e10059c829aa0146ecb4b9b69}
\pessHexLine{e26e7c4254ee684b8e3804fe0f839252f1bbd5a6b756b9f2bb8f1d5a7daf8c630f1dfd79046e337c09e415ae107579864ff88ef41ab1cc91052f97617badf1b66333537ce7c3110ef9e692873bbd03bc4947df1bf4fdf56d0a082f5c52d432418fc7f21d3474a3b15718051b9aa434fc380f5cf8fbaf462b9abf76e1442ae10078b92e7e115ad7e9e6f3c0781008122a9cb2247d4ae8fa53b5fc1e27be6d996b}
\pessHexLine{31799213783b3fa1dc7d33c16104d91c0c1a28f63e0c8740e3d8d24e45ff8131e1304292980137b4b0ef7528f4025945636547e650c19b256307dd5913054eb861168530aa70b2ad0cea2c4e073e6013ca29e4e3e4b9738029b1f8ff45cc8db9f5c8c9e1533debaf35698872b33d1738cf204a1d31f26ddb1a7736878e268d76f4389c433b279ea4a320610c30759a526b5327f0a75e011e3f9a69cdad9c55f3}
\pessHexLine{cdd96c6320f16314dd19ff8eeebe4fca41015e4aba79b6430b839bb03e81da108d28a84fce9fe1b47adf21ced839c5a7ba267af0cdd7aff71cd5d67aae3502aab1647f5e14e1abef7e74ffcffa17504b0304140000000800000021006c22e427d6040000e80f000034000000757073747265616d2f5175616e74756d416c672f5574696c2f46696e506f772f576972655065726d75746174696f6e2e6c65616e}
\pessHexLine{ad57cd6edb4610bef329a6e84504243af0a107210e201b0a60c00d9c36450f812aafc891b405ffc25d4a22da9e0a14c8b52f904b0fed13f4de47f193f4db5d52a264c9929de49044da996f67bef9666675d6f3aeb2bc2ae46caea913fa74fee2fc1b7a5b467cc3220f6810c7640f1515acb858701478df71cc427144651a7141835c8473a6f3e005c532e45431094511abb0901358c99434cea73266bab9be1a}
\pessHexLine{bef97e18788352cfb342f5d777d13b1689d73bf3bc248bca983d4f267956681208e16d29525d26837816fca0651cbc96e96db60c2e652a8aea5228a93cefacf795f735e1446aa6893da1584c3856759c82722e92520b2db394b2a9894a16b494c8ccf3de21446b4efca1940b11731a3225d982153cc32c2b2260027a5a648975a23b79473aabffdfc6967781776d291351566ae02e91fe0a48868808f6a1b5e3}
\pessHexLine{550ec6a48eab80862bcd29ae98591b25126e87eb4d2a9211a75aea8a00a9f08124ae98ba7c0b91ce9866d2468b00d29fcd150b26845c1622eea56532010789c8bd6956503eaf940c454c792c424e00dc451e2809a295a92e5082d0c422a2489afb61b9a14005b64e296254a83db7cbb353921e7d0b0689a19026d4169520cfe4e0f28452f24cd9db02027ec4d3e6e46a7335fdb294919e539fde08fd1b75dab4}
\pessHexLine{f769684a17dce23bea4009646d7d9ffa1ee1cfe62bbaffe34f23153af7e9fee3ef074e96732e189e3a7b5d1a4e7390d3bfa06999ba9a5fbcaabf6c4711a82a71faf0e12ad3c5137cd76e314ff518be1bc7496553803fafb4b5b39f159a84b234aee8bdcbdddc3e16791e57eeef11cc6c033f0fce216d4047aea8a659640a8da0680f9ba654b5d279259536329ac859cfa81bd26c951fc69951fc6eb96f2ce267}
\pessHexLine{147af7b4734e3f6d4c2e60d34144431b90b5ad0f5ded7e7d1568f4936aeedc925f2b0c7f6de9d4b517d2f1350003682cb062cccd580371503faf4488eedfb4bcd586c27c0d8dc5a4aa27a76d9cb6c80c63312789a827dd6d8bb9b1b9eb39ecb9346a8dd003e23a363877e0be6bfa6aab6e5b83d060f9018411803c7d29f7e93d2878614ce8c2a291f3da7232766bb346bee1dc0ebdbdbc53676adb2ee2155aed}
\pessHexLine{91fab8921f6a630be0fb5b19d4413e96078d4dd72de9fdf695a630a61f8f366d97761cad01a04beed2a38de9b6081656ad195bb276a45b7b24b5cbb5e044c01a6dbade0ace642ab950ebe6640bfd23006f5b78cfd759ad26f8f9ee1fd799720ad6ed7aebbbe85fd6154527a4db17dc7ffadb58746b87fb4fffd8421156becbdcdbea91e1be041c7bdb69780fea7b78e01c6c8afd74ed8aa6d6cb1e31b595de12}
\pessHexLine{cc5ed82ede149ac7fc616c16870396ea06623b8180e635f1d914d84a761ab87eb34f3ffee5327a122fe0c4a1d60cd841b9ceb27eae42cb59c233e19f9226d61fd4fca5d23c311737453aa7e5ecef263da9c6a130bb746f43c0e0bf7ff152d0f5986b69d0203c6c0e1b723d344f8bbc1975c7e3b72118cd9a24d61facbf9b83471ab07bbc47bb753487df39a0e3d8658d3a1fe86d23a6e69e27c26cde7d2dacd1}
\pessHexLine{69ca6c1eebcfd6a693235e9af6774570bd463c5e3a7f2d37fbeec7e22894c61324ccb047f0aa133156054ee70270565938991583627602b825c56fc3985126ea597642bb8ef098349b697e0a91ee47d0179a637b7bee8943ece5a61d2dc3469da70c7077f7683df78e6e3d33ec3dcf6cfe033fc5fe07504b0304140000000800000021000b8f67f5b3090000cf1e000033000000757073747265616d2f517561}
\pessHexLine{6e74756d416c672f5574696c2f4e61742f42696e6172792f41726974686d657469632e6c65616ebd59dd8edbb815bed7539c45d185ddb19d1917e845da1960924d8100e92e9acd5583894d49b44540261d891a7b9aed7db74f51b4bde81bf4be8f9227e939871445c99a9fb48be622a6f8737ebff343ceb379f2d2ecef2ab52d2c4cb2292ccf97bf82df37b97c23c57e01d76509bc5843256b59ddca7c91bc95}
\pessHexLine{a514b5cca1d1b9ace07a2fb242c272710ea5caa4ae25881a725967954a7197d260717da34a096f5ebf7cf5edf7af16c975630b53d5cf032f7827c52e993f4b929dc99b522689daed4d657183d0b6d95d97dbc56bad6c3bfd3b618b52a58b6f84158b17c6948b17a256d9e8f2b7c22e5e282daabbb7324b9267f3af929f819b002d6c538972ae9b5d8aca884ad962272d524ade15aa06270d64465ba1740d99aa}
\pessHexLine{b246d9b942ddf712ffd3363a041b91a1ad446a1a0b698f43e238d40b685542936e556d916b29eef0009ed3396c859550a345896f4d8ceb6627c9846858263f83b4b109d9b4b6b8798722b8a3fbca980d9ade8036169c7c60347cf4fc723406d8bbbdac176ce95a6656199d245aec648d6e9491b5a3c9ce7ed791799ecde74086974243262ad4b4961f1ba9f1c0c6542786cd7345cc66602a440de26253991d10}
\pessHexLine{926c52abad561b95216fb0066d5e5b88e75265178012e7724374aff3fc25339c0848e139c937753f30bf629912801fe01c2eafd062652df953c1195cd014a325f3041656d6f685b2a0a630497b5f312762a4a64952cadd0ec74861c5145699d9ed9c1c198a40a45114e407311bb77c194fa53889272e21bdc3dd19c613fa107ef3eb2b3f4ea371c6e36a53b6fc23c92201543005f33f111f0588e74802152440}
\pessHexLine{3c378c069c3ba093d9647f9495418b3139600168b66eb20c77a9a25baa31ece07d447d86cbb3a19d6e1c68bed3728eb0df0342435618348aa248d93bc60d01456fc11e0cac0978e8fb356219cfef4dcd10aa615f3684f844699ca6dddea61e26de49caae90d80a7f870e9a8802d2a26f2ecf0b8d828b67e133a58d67902dac217c5d7a85dbe50952fef001d229fd9f39ca67eec8640880a9a331fd12af279d75}
\pessHexLine{3dcb5984a21bde6e76722b9c69bf2fd4c69241c441dcf9b45b6130add59aec5183d9c05a90846b0abd5b64c379848e6148a2b9306538fb728271d2635ed90bca4b39eeae4cb32df854690e817064774f8c6deffc360acf098b3185abab2b86267ef3704aa64ba3f169187a5f7c01744ff079731f92ab03bcaf0bd4cca70bff9bde11fc6fa24de40e56f52dd547d2365e5545fb55a095a120ac90bc312683c621}
\pessHexLine{eb9c238082eed1ac270563c688e8f0cf454cc3cff44411de01a7401e936648fb12fc0caa930c88acfcc915197f1519c768d9f9b76f977b84491f344d274cfa5f0a93f6852197156286f2dc00228bdc15afe0e7d0f5c4a14ff4e6fe5c788a1537475010756d329f197f8bf98f139f5ecfc90ebe8662c5a7788bc2d0c525351918d0b473ade7176b5075228fd822942ef6cdad44d02296f7586fb1925a57997149}
\pessHexLine{5588fd5d14b47145911f296e3129af5096d5de1c56d8007d22b46917c27f72014c48a2ec054bf8001afd43dea414d64e8cd7218d6e73f461c21be1f38fff009f0dda98f650e57cc65cc85d74f23c6c190d43925ddd92d0ce1d6c0eb6354de3aad9ac4a74b0083cd29647fa53f348038fdab388731e313a09673dcc6d6d421aa6d4596b9c59abc14d2815c9635233c4792914a1c221eaf988b77a55c868c4d67b}
\pessHexLine{b7db57221678c57d566fc6568d8c58c1e7bffc0de9fcfb5f20f67b24f2eae3a2bedbed220b7ad0a1a04c0c83f4ce8794d216b37951ca5eeec07e00053e47bcb5767de69037cc064eef9a08c084265a5cd3a46e73801382d7b5241f6e2df3987a05a64f959e148f844fa9f941050414d896f734281db6cfbaa021c79304a5250970ff6a2b4fcf71717b7ea2b647ee2912cb5e36a3d37d0cd03f2723a609aaa453}
\pessHexLine{978fde9803e7a1b679a7f4b16b4ac165161b30547d8f773eea971feac47a9998304cc757d9490b3f19b6d04ec1aefd8aca01454fd4bd9f731716570bd78f0df289e3e46a8ce8d5161117388f9fa754922891c4c47ba2f86ae30bd617104f93b63431da28d67970e3e7fb2d6e9f65fc9545fa05616ebae017e784c3c8985d175aa4b4968eaef53b54079957222bb822459da6725de6116b0fced2908a9cd27bbe}
\pessHexLine{24fbcb6bbfc20d5b7b44ab2d84bd07586403443b32f8e543bd6677bb1ba047f5d1a3183d23ad568ba6d024de4338ea6c63c80e4a4a2b7de77497c37da3399ef89d28edfa0391455b3ab75cb7bd04a492fbf6e587893ebb98aee15018ccb5ae876057657831a8681076ea756473cc4c6dfae4ec12bea8990e686eafdd009f8ea16dc00e8133ded167bb89a6de7a3af5ed04f7c8700c06a384c6745a371ee32c19}
\pessHexLine{85b5b74cdb491ee1e73179e88a41bb420b9388515b757f3120dff96a67f2a0a4ebdd7c917324dc14a6467fcf6d25c363acef40209cf1799ae80ef2b43b79e4739791c89d509928b3a0ebe50979dc488cbb0205b0ea517a54796fd1d1c32c866f72dbc69873d491465d2f449aa14ec7d18acb987cadb38a5fafc09aedb6f477517e119a8fbdfedc534cfce5e234e02ffae5e2ab38c1f501449f63b944e0cdefdc}
\pessHexLine{c791e8df1fa1a9293b15f7a9c22910256bfbf14321354f72edc6e8aae5985678e4c94a5df0ad39fac4a4d52b024f57f222ec42c67f70dd4594a2c80cc88c1b1be77fd7edc4a7be438987872eda081e9e62c0b843ae13e96a91ef6d2245704d94e56a6b9052a8366270c5ea1e45668ec62ce8f2245f5145eafbca608b83095056be4655f21e9f11b69feab365c84691e796e4b95e33f3f5d7910130437e812b97}
\pessHexLine{ff67578653ef0ea7ac968f01000f3d0e80b81d312c5b649cff051d1d466610e0d803cb37a6494b7e50c316a510e5ad6b4974264b7a59a716f816c1e28b6b0c0e0405d5036ac4698c199e32220dd15b2482c3c73134bf45a814971cbcbcbec4b48c7bb0c30f65232e7cb7545e96f0f9cf7fef4a0a4eb6dc3c27b6ae374baf4e795ddb0b03cf3bdd88b4b3c03bccc9b9da6c64c54ffbd4c0a1a34d9e87d709ca66}
\pessHexLine{6c058e1b7e4f6c52bc4bf837b93ad174b568343d40e4f14361930e6d129b09336130d3a7704be02642f2759d9f0da6e11d822cf7f9c7bf72f7eb5f22a2a9108e736acdbc958339a327d46b8a727edba4b480462b153dd2ea58e5488981b4a440af4251a08d7aba579b6857d7e504b107ee76d86f3172117504917363ee1d98072a728f27f33135efc1f388a37a7a760ddf838a0efab9a11fa26bb15ba4862f6a}
\pessHexLine{95706545576b9f48a6e188cb0e5100614cfc73682a6f03cc3ee1d1837ef832ebd2ce0f6c6477d177ad4ce13188138e93cb9c23fe8bdcf1b8431c179f075d060c48e9ddc41f04256064b1dca7fefa29f1d8c7a27f8cf17639ed73833fdb2691150fbde153020629154c3449e84f98a37f7fa485e8af95f49dfc07504b030414000000080000002100c17c7db9dc070000c91d00002c000000757073747265616d}
\pessHexLine{2f5175616e74756d416c672f5574696c2f4e61742f466978656457696474682e6c65616ee559cd6e23c711becf539461d820d7e248cb830f8204585edbc902f2fa4f89032cb4540fa7c869a439c39dee21292ffc007e0afb62c00672cfdd8fb24f92aafe993f9122e5c8498000bb2467babaeaabafaabbaa5bc7a3e859b1bc2de53c3330980e617c32fe10beaa52bc44b18ce14229b0831a4ad458ae308da3af}
\pessHexLine{51a1d0984295a758c2c5524c3384717c024a4e31d70842438a7a5aca84a4640e86c66752215c3e7ff6e98b6f3e8da38bca6445a94f6b5b708562118d8ea36851a495c228928b65511a1210b9a916176a1e3fcfa509af05216b0dfdc54815bf1026fe58e6a2bc8d2f4a69b2051a390d133e1726533289afc494df46c7a377a277e133b9c174b496a9c920b153615d94a98ea2ab4c6a78ed2c8c662522386050ac}
\pessHexLine{736d3d5a9046a40f39158afc9d4982270b1aac989ce49685a299355016c4953730fad3b34f884da1e47782e563802fb35b6db5943897da60a94190fc5c18044de4b25d1d95648cc8a47f372dcfbf2ce582ecae50dfc4963f8d53561b45b958a0a6e0608ba8d64b66cbbaff2d7bcf848ce0024ab1861bcbc7cd2891c6b2014a24a808e715793d2df26989867f2c96157fcb725ab1a4e464c1a522e5114f1b295c}
\pessHexLine{a1826a99921f9a0911694a69c4ecfcedf8d98b2fae8eaf8ad9ac5012723434e3ef1a8a156514f1a63961884f844468a9238b40c7400e2eab84f20c449294b8826f19dfc005f0947d1ac2e939853587c1185e811d1846ce3bebe868e93259e673c885a94aa23d13ca3e173310c12e7b60ed5164edc39f859af52c0d36f4cb2270763a4f84230278fbe32f9b7845368e617c04ca4c8ad944a1fda415c73148e58a}
\pessHexLine{df6824f54e743ca41f525f9ab73ffe1a451fbdd494c2d7a070b1103592090bee4343f68184027827bd195a23e750e37248cb99da43535a30f5fb78fa84a5f07731357090cececee0e910de833a8247365b6901326b13c71b65cc6459ace9bff64a77d0e5003d9030ef458fb29d000fa550f2e259606eeee7f0792df66fd0f8c1639258237a208f8d27dba9fce07e222fd294e97305a4e60a6e9ede8074bbf0ba}
\pessHexLine{4f754371866a89a525b67164429bd0a4c87182af270fa3da3ab521c483a7bda173d8ea2aef44c92d4d13cba5bae54d29c68da16726175e76e61cd9616284f15d47d1b6f4e55d232f26bc47ce54b1f624df0b7ac0436378e217fb5943f401d9decc0b8e946b07bbc1e4924a6772662e716688d56b92cbc40a215b5434d36b78622d3fddaa351062d3b35213aa2c8b6b6f8d95f06fdc50ddae139862e776d0accd}
\pessHexLine{d484b39915b86d76a193c94c288dd6c49b1651dfb788f204721e0e1d21194d0cb863aa5ce663aa6e030e8f12da07375064f5072afb3cb754d7be3a663604fdf46e4c5cf203348d4cd3c7c4e45458add6f7fa4957d3e9c4e3740efbf26175914354799960012f8313d7d4a3f05a61578735aad465413f619e74008690e58a01123a17b73b1bc9b5cf73b21a40fa0dc847b879529c38dd5742eb625aa374c0a2fe}
\pessHexLine{2ae625d1e7615fdcd9966b69ef49002b740afc757812f8b941b7fd7e700a059304a756b0379b78d2651bf01f925356f98169c5b24d5e594f2e3ba4fc21089df603215ae10623e5539bc03efdfffd3540007d1bcb5d386dffc0edb9ed22722a678ba5b9bdaf16fa6a698af95c611a15e41e61574151af4836d53e30fc1d9605bc3142aabb5b28bf8dd9b91d95bf1ef7a5a55e112794feef6c7aaffab5a6d37938}
\pessHexLine{7602282e059ef44075c3785b90d10726b7a6595b3074086e0b6c914e27ab22a7634db126e986fe3dac3bc65d01a32e807ce3403c38000c681fff0705616b24a8308735b3e90dbc7ad52b8527c3c78ad10101e14e6d573c4c26cbc70e0741e590d0299414eabd5161f183a2727868b6c667bc2b3e638ecfa0bf86de7fbf1733aa6dffc1a0f1d45ed0386697c5dade299428a8a21b9815e5f616be7f2edfdac8db}
\pessHexLine{53705d5bf7b4c16cf6d45e0b1c7036ae59e375698bb4e7bed71286e14e496e7a7bd6dba5958ffac4cdf5efa4a33e7f6fe5c3f7e48fc1c896e3c04e4e06294e658a0d1b6f7ff899f9b89382b5c0a8938d553e2b54daf2c067e83de9d81fae4f1fd735ff6c8b1b014ff567cdd951832811f0754548d619e6f62651e6a352e47304c257a15dfa20e62562fff0e80e1ec130beeeb5976f04241da2bff75d21bda4f0}
\pessHexLine{b2a91eef479e46b19d6448b6bd0fc1122cb0f394e99e99a83e6a1a94b9a1824efae877723b990a8d1a32078e3fcf1c3c1afded9ffef095f1dd028d1d5939be27b083ae7f0a34b8efb373e7e7b935efeebbf2c24ce6c6ceb5e0dd3c0aa93d70bc6a66f2839bedb9611ddc3f911efef2b7d5d4dbf9d43b85c14948f433be3dcb02f6babba3e13b0c87debb6b28b0d4b49a746830bef9b49777a48953cb621fb68c}
\pessHexLine{70e493473392f48dd8d3b060f23bd703d455269d2ecd35c3aca548f9aa67db29a88255773ff0695a7d61dbe0aabb706b72cfc194557dd25939e1d5fdc27c9c32418cc253b51398808c6035dca92150d73eed90bf7fe5cb83f66412adfcdeb2ea5d2db8dce555c144f95b14be9f6c3293ef1154eb2c507d5ed42cd8bba9b73ffc641bd3ddc794b04351b76263d05a6ef699a9f00a2dc9b5ad95b3b57a6c5b4ea1}
\pessHexLine{8d51731f634d0d3a4cb9cbb7f33d2699ba6096369360b687640ba79e4ceb66b8d171016cf6ea7ea37e64913e24c9796bf95f48f4dc66fa6fffd891ec2b22bd7a58b2dbeb181730da19ebdcbebbabe6d6fffe0a692c42983df2eaf6af90ccd6e2ff8b25d1a1e651970447d07964397cf01ac03cedffa58e5fb5fea2c7cfd1bf00504b03041400000008000000210071edc166b90700003c1a00003f0000007570}
\pessHexLine{73747265616d2f5175616e74756d416c672f5574696c2f4e61742f466978656457696474682f4d6f64756c61722f416363756d756c6174652e6c65616eb558eb6edb3614feafa738c330c0d92c376dd15dd26458da75c08036d8da620316b4362d51316189f4442a9676f9bb07d823ee49760ea90b25cb76526c3fda2414c973ce77be73e3833078ae36552e6e560626d1093c3a7df439fc58c4fc25679b195c}
\pessHexLine{a629d88f1a72ae797ecbe359f09aa79c691e4321639ec3e586452b0e8f66a7908a884bcd816988b98e72b1c45d4282c1ef894839bcfcfef98bab372f66c16561562ad767ad2c78cb5916840f8220537191f22010d946e5065e31b34ac572f62d336c76c5ccec99305ba1f9f0fb5b16191105c183f0a3e063782624cbab7093f3449490e11e8eff894843a272b02218fe2c5223366915b2282af00f6650eedb15}
\pessHexLine{5a0abf164c9a220b939c731031974618c13bbb40474c4a216f8035d7080423c95506048f09b4b8912211b8cd805128531bf0d796c2cc0085554096a048a960c372612a40150b294c18299ee06e81d28348c918555012982450a314917396141a94e476fd379e2bf08ee919bc31ec86c3422ca0bd82a56915b038d6b5674a7413fa57c4050f160c3e8547ef055d0d578ba7c0128386b98d39dab0582f40d39d7a}
\pessHexLine{6a5735d2213278c3d2620e5b6ed924ece541aab6219e08d15aa8bda1127bae436d068803ee7747803058651cbd854a45459e73197158f2959071401bd00e93ab344599b52743348696b5c98bc88284acbbfee9d98baf9e4ce1ab270f1f9e3efc72667879f6f8f1e3f0f1e75fbc9b59aa696e3707816419d7c8638e7cb47ebf4c6fbc45a2dd7784d2cf2236abd92b27f4d223cd8330a45d45ced25016d91211ab}
\pessHexLine{71e8e0a9c8e5d61188c0a25ccc00758879d26e4166ffec0e4d4a107046379eb81f707611002ea311dae03e102733a3e8033a0bde83702abc29b206de9e37744f8dbe2f5129bd4fa3976adb69d4d3e79fbffea69fa8d41f700a175fc3a9fd750d9fc143fa73f786d27edcb515d783e09b6b8d51f00e4327cbd8eee1b9e5b5a7030a835119a80bfeb368e5497afc625d44115dbc3e7ef5c41a7702177607dccf44}
\pessHexLine{4f2572d45b3f70ba88e1c87ca48eb556b9a08b140680de50e862b2d9a82d7e27176f95f556dfae56e49cff3a17499f473dc37ce50462869b3d729164e988053cc5dc44902275f08a0853bf861551f9ac77e4fc297a1db186eb1d1953bbff9d331de1b2d920e691a2c457273563ad95bc34c78cec9c87d13fc73d733c601d3977778e985dc227d69c89e8fbb059a7e503d1d55a9f6fe19ab201496ea44e6d7eb0}
\pessHexLine{fbe7f5056e0993c31cf5c9de753ef752e868dad498fd38f0128b59ea02753781065eb0ee4306ddef81734782af91070d20ebd664ccba754e5dc316f969e3dc32f4e2eb1a45ab2f4c1a60a8189527335d6599dd6c636c0d62d59d201cc783718afba6bb349dd607e1ee34a8617fcd990d1d7ecb739782113f2661211da8b72c2d38559aa67cb82ae4963137f234390635ed99ab649e9a460fabedef254887fa9f}
\pessHexLine{305951f22ae1dca22b0fb9415a37f88c3be6df9a6eb880eb560f5895b5f9b66eb51d4f5de591552cc66564b86eda8329799a6fb8a46607c957d791bcc0d627e381d7e4d8cea5a91474fc39418775f3757dfbe40abba2d102c69a883a419e5d7571d1abf9ee127683ad97b694738950e451814d51c22272e7827a944f816135cd63ea213a178da844c0103dd08aa176ce0f6366b87d17307139008559adfbae19}
\pessHexLine{39381afdcfa96911cbc246924a3adceb064bd80270bf6ea177a735abdc0ffb68e61fb8a1151ff9370bbf4f747a47b5c5b0a542e13765e89b01579c5d9813db06555195a3267ebc84f96635856c68dcb098f5a0683637597eacb81df0f83d2a9e536358f57c65c672d9a8f026c379a5f2854d5903c4114d863a4925718e48db70a1b98681aba7b7ed60702c2c3053fcee8503e529e4371a7f0e5777888d731b0d}
\pessHexLine{b8abc93f78df1c56573df51b4eb576f49875dc9660c4963d6469cc290f1b74843687adeadafee150b4df50edfca16071b5b0decf0dc5899d16dbd9138d5e540b3b0c7137f968f2a44d6f84941d2b8723a4933f0d70ba8d566e1c5ddac97138227572509f36997483ef9b46fb3ad4aa23fd7e653387dff3d7fc9d8cdcd95c895b77eaf8b817d67566eaf7efbb57d793c150672be5802234265475321f1f154644}
\pessHexLine{b959a1b3e5aec28683c37f89d060ae702187f1c4b38da9c2e679c0e7583d850b7ad2d9d0ab8eb409bf09c2b4f2e26c04842ec45a084683eca08de75e1575e9f5486fe945624591e8b595fb777631fb436db3bcc546832227a9a72b8a956565fbc0bd71b2170a2c4d2c8ea9a7988f36a556af0fe0cbba634a85ccf18b77af5def772377e8d389dffb3a725bc494c4c6ef7a0ff5773af35e993bd09f7743124185}
\pessHexLine{9075fdaac54fc5dd69fa502fda0fed02d35a45755dbcb41dd3f0216ac781e863ca834c48d7c06c724510b52de59ec7a9fe6c75d8ef5e13fe1f7a7bd24e6127bb1de70710713a3e6b0ca688666028d234dcd24317e02cb051429a33efb5334ddb17236f88f23a3e7a5774af88e5821e3eed939ee792ae12de0be591f1aa41f0d89075007c9ab55ad8cbff1becdd39b19bd37ec1480d35e73496d55cf43351d384}
\pessHexLine{b74dc6867a08ec991a523b5883a3b0524698931ceb7d07ae4fddbb12f7d427ee1d5314e5180685a6de67fcf2a3e876d277614b3ae60ea1737cacdfb4ef0fd07ef67d30f74e1df74678773f94c6b5b3eec40bb11ca308fc0547d7897d5440614878fce5f404c9170418e3c7dfb76993f7324e7f07ff02504b030414000000080000002100c2ac2e64ec0500009e15000044000000757073747265616d2f517561}
\pessHexLine{6e74756d416c672f5574696c2f4e61742f466978656457696474682f4d6f64756c61722f576f72642f416363756d756c6174652e6c65616ee5584b6f1c4510becfaf2884907693dd89f18183c148267224a410f2423944c9a477a666b7a599eea51fb617c2351237c41fc88503fc02eefc14ff12aa7a7a1eeb5dbfe22844c296fc98a9aeaefeeaabafaaf7ce34b9ab972b23e70b07a37c0cbb3bbb5fc0235fe0}
\pessHexLine{7d14cb140eaa0ac24b0b062d9a232cd2e43156282c16e05581060e96225f20eca63b50c91c954510160ab4b99133b2920a1cbd2f658570ffdbbb870f9e1ca6c981770b6dec5eb7173c455127d33b4952ebc2579824b25e6ae34050088fbc50ced707d53cfdc1c92a7d205c7a4f9e60f14c166e913e9447daa5cfb429aeb1e83bde4698f420cf7d4d7f39daf2cef493e453b8279574383d267f20dab7522bd025}
\pessHexLine{2c0de6ba5e7a4707ab1b0f906b651ded6593e490a0004bf8e46c404fe704c6725949b40104a79da8080adea05bafcbd2a29bc0f142d2ea9242b489d22a17f443e6645f8919563685a7e4817727240bce872c3c82b4f04ac02dd87d29d9233c783501ab41e9a4d07e56493587259adabb7086092c85916ec54117b279a20de5e8088d65ef58963297a81c3b568805679c372e7d554d8f193adeda578e7e791bcf}
\pessHexLine{35934a98d594d0a1f0817758d4e8644e36b93706558e6948ae12355a220c0ed3b39e9924d14b54e7bf6f33b79eb86940a7948e818f204d9dacb105eacb10a8579e99fb131a3d0df87b0b78e288b59ce0267336bc4e81e22db0ec29807763a2e1e706873da0c87e8151eb688fa903a35d78098dc16df87c3c4e80be466bc852dd9c34abc7eda2e8233da27cf332d8dba7859218a72de5e908c97007be82a11d1d}
\pessHexLine{4805efa76fff0c5c6b037c1cb93134de08601296024791562e7346280ba36d7e324a761bc618467181f5799e11622564e3d3b77f91372229c24e925458d7620b6e19c7f13eb11b9d0f0e01d82cde92be76cf0dbfe380d47e04e6fa9052d260b6a2e5967408b4aa56f07c73ff0950e561863f6615963db22f1a1a1f50f57a93734db98e905ab5dab12e1a0da9e302e9423664c368a398219a0ce881c8b9d43b4a}
\pessHexLine{b70ac592f97d7074d3b4b40989a19c5d36a657c3cc350e9c307374db8c371e75e5d06cc0f0a70eadfb46b6d077c510110a67f38ea4bacbf7f5b8004d782dafe37f21474f489b0769b2dce3a4ca0db545d6db8a5488d4074961c98ee24013a05fb21ee7b02e2a1ce7c34637df6f0e2e42970ce1f4cdef675f91cfd75448fb5ff7677f1de1a53df9f916e66c43b065242f8dd534da7ae40b16c7f89b6434b81f52}
\pessHexLine{97a2d6d535c6ce25b5b0d87b0cd6429290754601f9b38ad447c09a248b0f057db3b2d9722f9a052939a35de4dcf76e3794ec5a000657e3cd5d3ab122847dd087c69462a526cc99e736c849c713d20f085187e7acfc911672410631c3f942289a7746efce919bb264cb29a367af4a5d155be8db6a3dcd682e93a58dfffff3379863783e9785c2d577bda244bab40165f42d172fbaf01ba4b8419205b7cd0c46b3}
\pessHexLine{15e81ae762dcbb6ecce46238b88491b01f9740cc0dd274c5c908228f27d23a56173e2a0d480583a084f3465453e5eb19b6357005c6ff4ff8de76f2ded39376363faf8ff7fd65186e0c2f16cc42d0c471c15c16ec9aa45fbdbc462d6b682ed0257327c0364eedaaae2f2abb10cd22ca1f6d7d81ca5d0e5e6337acc98fa5aaf7218bfeb83037331ae6d14957e13418508f777405f58c3da32acbb65067ab2c177c}
\pessHexLine{77e9ae6a7be70f16fbe08cc7755dd8046302c399ae7d7fced30e1880ab284c4cee70d939c3f5b9d34c47d7c940af2e3f4cf3c1c0c669ce3e66ea8aa2c898d1bd18b2efd337bfd18613d820773c531c7aeff5974b3a9593a4c679b8af4ed72ee025f5796168e23282e780fe9034e1aaa22fc90083bc4c07f946fbb109e1cda4afd96c4dfa4683bd6eaf2dbd35a0fc183edb3a1aac97da991e72453561423412b7}
\pessHexLine{a568890f4c1c7a9a313d02373277acb3a53e6ee393f6beeb3b65730deaefece1f312d8f27909d08c8b61608ce533ec9c7433d3e57084bf8c2cda3bba00e287e54bbbe9de5a724e7ffd63c0a0edcdf326bd93152fc675d509d194d51526c3ffae8574471ab4905e07df61386c08bd29de6dc67af98e71c41703e525c81222e3051f84fd0b504b03041400000008000000210062aecca1be060000041a00003700}
\pessHexLine{0000757073747265616d2f5175616e74756d416c672f5574696c2f4e61742f466978656457696474682f5069766f742f466c69702e6c65616ec559dd8ed34614bef7539caa424ac4c6ec4f4545c45eace85221016d01a952511426f6783d92e3f17ac6bb1b56dc56ea7d1fa197dcf79e47e1497ae6d713c7490c45b08290f59c393fdff9ce3933e6de247ac4ab55cd2e7209a3640cc787c7f7e1b726a54f29a9}
\pessHexLine{62382b0ad08b026a2a687d45d3387a410b4a044da129535ac35945929cc2717c08054b6829281001291549cd1628c54a90b89eb182c2d3278fce9fbf3c8fa3b346e6bc16536f0b5e51b28c26f7a268c9d3a6a051c49615af250a905236cbb3e2227e5232e91e3f23322fd822fe8948123f27327ec6d3f34bb78a1acbf8bc208bf81549244be25f96f48244d1bdc977d1f7f098a1220a15bbe212e3ca0a8a32bc}
\pessHexLine{1440ca14b4795203cf324165149d59b9ac60150a5fd15a50a12342f5b410801ffc1a1842640495928cdd58218e1fb588a357f83de135a258f13265e5052cd8c4ead40ea0229445b424c24c502f43742b8a1fa52c5631a00241a34b83c624ab2905a6d698645409270522695c10f096d65c3b42714301929b143498ce8460be985c45af7f3efaf1002a52d13a96f4667a7cfffee4f8c1c94c9952dadbb051fdb2}
\pessHexLine{2ae812ad01e90264c37568f0460af44be381c1b2b4a15093f28242d7dec9d183c9c9c90fb3387acef1718d3e01af31128458b2052bd4837c55290405431f049494a6c8a80cc5648ebf9334c5f0af3c12ab5833a8244b84992434248fe2c8634c4bfa3b4b65aea8308117269d1a1c07bccde71b1dfe9b03159bca96925c996c42496453a3a40e39063499d2cce0f558657464a06365d54898025a1e9b7f607a1a}
\pessHexLine{01b0cc2e3db418a3d2d27e9dc0c8acdd85a33120a0d4c83a7f3555ba4c1114e123129159ac742ccebece847a90d2045386022efbdeeb05332ebb05f8a2be7bad77fb644c504fc3326abd1792ac7c6d697791814bd2c23c2fe49c67f809b71b3ebf83518edfd65cc538300008f2146e73f14c4f114494134879e065b182d77ec3017a42e7f4725ed04c423e4331eefaca04ce3543342700e1428e9205bfa26142}
\pessHexLine{846e0c696f342a14ba3d14f3fce35fff98b5ddc19c3a054382b1cd1fa9a383415b1fdeaf03373301fedae9972a1e52aa82e545a31fe01f822d66ad3e446fb46e13e2d35b2dbdc18d7aa31d6f84bb58cd13a2baf4060770f1c3bf9013349b97f4467a60d7b9bb46069b63e5d00052747e5546667aafd382f607a423b798fbe9c3a4546d28a8e984d435c36e54d9c92cc2a7db0ac617e4edf6827fa7fd1de51683}
\pessHexLine{807a6ecf1857dd06876fbbb6bbccbcdda1d9a23738c2c115bbad93514f1bc8c79007fb14ca642fccd008856b1e745935aadd706ec1d53d57818f332e6b8bfac08e5e9d1c9c7938b02b8ead39a4bde9b1ca51bd65ceb26c00fef3ff9900dbd97bed38827ffcf3ef2dfd6f5f56020e1b433dcd711be93b1b3ce3db1d1b7950d34084ec1738e3b12af4416e93f32de25f8ff0bbf1fe64da7f0580cfaaaa5829e2ca}
\pessHexLine{0069798d87787574931c3fecb987951373886b8f3c6b4007edfc5b117bb403ff6f33227ad336643eac19fff07ef721ea333cb17ce8fedef54573e465b390b5ba43599a185bfa0ec0edc0b1dea98b40c2dd4541f74311326b933568badd3017cd628e7abf6da19e6a096817116b0ff628786a8f947702ed77c2e32e26c671adbe86d7eaf681b71515a0fa3b1b4c41d12cfd72af07ddd61230c0195646116b3b25}
\pessHexLine{51e36c1055b7f0d278e48dfa2369bf7b5d9fac8ea53a27ee8c6bd29a181ea2e39072f2007a62577667c3caa3671ea96b71f8bee0825db9b358c94b96e099d7dc8ac349a56ba511eebd803e25b4b4ef3da8496549b962efda73abf5d6e94ad0bac4ab6d5f71f8b5692ba69264f76e9ecfbc5470be7686824723f76ce2778c6d7b1dfbba09ee874e5cdf107d0db55bef7889f69adbd39ff186cbd2a042ec26c348}
\pessHexLine{95fe35ce6a6993b956c5754daa4d0d411c5ade133c63b5f0dd654fe83e70f5b329d569d52e3af333e036a13c9fd90dc6b9254b533cff4ef71b6b03ed168daf428a5bd3355da3bd6af547187537b35bcd1544c8e07619ec78b87ff37a1f0c766e0f5291c324d34138007183ef8103a7db14540c073ef81dcdf533d9d42983016e5bc70631659d1e033177dbc346bf7f6ba7c1076472fabe78ea74edf7a7b32f63}
\pessHexLine{9f302b7aa6a04b6bfbaea4a772fa875fa70e76246248e2b523dd87eb5004dcb5af15fe50ef879dc339115072308dd6bec655c34a0d2f3d89ccc5004f8714a79a79efe35fb8f68d2ffdf679d47985d8f2fff093de52a9c4947869c6bb9cd26b82ca088e0c1bcb331b062fa9f6ccbc094fa77ad03625bb6c68189b92a9fc7f66f4b96f71992b85b7c134b52fe3b6cdd7a36193f5686da61ead3581433549119ff0}
\pessHexLine{e4b8ff54e03d9a3910fd9108434094282673fb9bf0ff00504b0304140000000800000021003cb67a554f0800008b21000037000000757073747265616d2f5175616e74756d416c672f5574696c2f4e61742f466978656457696474682f5069766f742f576f72642e6c65616ed559cd8e1bc711becf53541004206172a45d050a4c790dac14c9082039b2adc0418415d19ce9211b18ce8c7a7a56cb0479803c41}
\pessHexLine{8ebee49000b9e7eebc899e24f5d3f34b0e7765afb4880ec2b2bbabbafaabaaafab7aeecd832779b1b366bd713089a6707afff4217c53c5fab9564508e7690a3c5982d5a5b6973a0e836f75aa55a963a8b2585b382f54b4d1701ade87d4443a2b35a812625d46d6ac7095c9c0e17c62520dcf7ff7e4e9d7df3d0d83f3ca6d725b2e9abde09556db607e2f08b6795ca53a08ccb6c8ad0385267c53a9cc55dbf374}
\pessHexLine{1dfec19934fc5ab9f099b9d2f1f726769bf0a5b9cc712035452df442b94d6a56e16f9553b8320b1fabd24407671fe779eaa7837bf35f04bf045c6f9c8682b4e2b1935447cee4593983d858b79b4779e66c9e42a4b248a7a9a2c919a82c06365d59c893a4d42e085e6d1034782bd6cf13ab11862a136d50163a32c90e81a1ede6ef721b435eb9a242b00d225b68fc2f73e90ed5052adb41646c541917c263334f}
\pessHexLine{f0b02514de290cb0d88b43b18914da4f0629ab51d7659e56bce7a3803d915716e8d85a65f561527494f28659ed2a9ba13c8aaf8cb3caee806c340acf2ccb83d75f9dfc6606852ab40d9dbe5a9c3e7c383ffdfcc14508af36744c3146ac44d453bdc5a310627986d6a53552818a6343bbb2b589b9027da9713babb70ab7ccd6b03219ed9faa954e61b8eb8393cfe70f1efcfa220cfea46d4ec6950eb1464fb1fe}
\pessHexLine{aa843cd333d299c988113f25559ace2385816bdccecf105681c9a2140332867706e3b3423895a525b92518b5756665521a5065596d0bc62be4a8cdd45697a8507783b51fa7145f73c44777ddebdd2f80cddb68f3a180ceb21e93c4388796f1c21070cf5827f2eb7b0c9ddfcbf2bfbca39d6001b8f55f61226e585048c3e414de804c7f0627d36900f86f6232121bae984ef78760718622ef7ff8272ba56cf3b6}
\pessHexLine{5ca23f590dfd3563b5cd9265ea960dd093d50e360ac37571e6454df9dc3d827cabd76aea75d0d0fb1ffe25607d2b78c02a47ab4b83a482c900aa8705cad10ce740895ea81175caaeb503caab06ae9521a33e315eb2696f6a143859fb3350c34cdb2a589b38d3bbc7cd69973509a09a5b3c72c7e40ea6a2713232cedaa670065eed19ac76a8471505321d51b5be72f85b5f29f2bbc0d1b1fec6688c4211e5db82}
\pessHexLine{78f1b6718891ce310c27c70fce4effa20d004482a55bf92622facb6aa090e4d6164e1a880a9b1708598d37850e4b2d4d9288dd37456c3a0a599ea0da5b046c425ac6ce792ca844e3d91eed7567c722aac47b08ef031c7b3dd43e1b2a9c7903066c36032496a57ebb4c75e26073d107ec65ad83f1d2b78d57cb19effff68f16bd1ab16390dc2cd95ad216fbfd85f5b25b6424a95acf2806e5dac6e26c27dae8ae}
\pessHexLine{a605a2ca53f04a0a9501fd3e431ddf395d7c384078bba3d605172ff0dfbf1f22e19129216351109ea01f13f07f93d5d958bcc99a53d029d671fec75460f9235ecc5c76350597c95c4e77131e8f6fa9bde209bd55e9060ccf43778f06bc79d3908f3fe35e5ace06a77f55d791e2efba7444328a2bac81d45ef5cc7597af2c09b61cdb0a2ced52a9a9193446669f8196b4cfb24488ca8f8111af1bfaa27785f547}
\pessHexLine{3d5ba3ee0f1012f4a6d396eddb503c9cb835dc4dceda087bae52c6b93ca5d242d291939b6e7f10a2dfd4571cca8e5e7f1d7ea05b859573e87ef1e84bdc7129239bd48d51354afdf81fbf21372f8776939ba3cb45a89121d8a3e31ab1d9d01b33f65e98284c42225f672b2d4ccc43b3defd592fa07d7a8257b9152111af31f26b707659ea34b9606512d47cd39edb354cb069e33a12cebec41fbc29ff467ff2d1}
\pessHexLine{c7a118de095d24e862964bf86303c2c38711617b2f3ea12f0fb8e03a07d6ceb9eedc83c3ddc097a2e14e5d79133c86fe2340fc918f54fa8d7385b29f0c9b6fff4c81fdf195a36634c6b407434d29b7bcc2d35556d1534fb70d2f9b2bcc2b1aefa7ea36fc1845d75d7bbdc8cb30ddf0b20f6fbaf076dfa0b88907dcd5554dd73e1b8034daa9b93f6b5e11a4b8fa55576826544cff24428abc34dc962ce0fe403f}
\pessHexLine{f3b60485179148c4fa9c13c947d184de08508e526bd92a9cf6caf65a6fb77017bee7c244489c9dfcccd8b277edd651cace74f436d37b64e0089023db8ac71ae7ca1c2be4d0ff38be3d28ddb4ceddf5f39e67c815c7f0699e109e7195718b883c577708c82804cd8460701d32dd32eb459bc54bb2e353e7b0a8d8e7927ae34679a783aecb28ccf463090e37cdec4e22b5d98b7b545992a7f13ed1513f59a486ba}
\pessHexLine{ec922b269ba47565cccfbcd200755e8f41bfadc4aac1ebaebc031bdd793e96f36334cacb1fb3ee5e75dc751b87b1f4fde5ddf86f58c54e86c932f4e6b42da487b2f5d2c988d20e27ed69f541d216da378dabd1e638daa86caddbeeb8174641f7083cdb816e704279051ca7b469a7a9a707b22555fdefe0f5c12cbd38d0b64b1460bde0cfbcf4643619e7095fb4343d5dd396b54ff5824e9cd38b3c0674a4f17a}
\pessHexLine{2a71612c25411db4f54bfed138954bf9d306a828b8ae1ef8993c74639e69dab931c70ede98d8ec0b71d0d3960d88239a576fabf14fac982d07aae1cf47e61287f87926a10f1047bd52ebba13bfd49b2f7a301d7ce2ba712a0fdfbb8eb038f921f688fbcfa075d98626fdf8efb170f12ee97d7712e8075f90146022fd1997cda35c2789890c7df5d9ec8a1c5d579af2a86748ee23b965c3ba17bd6045e0ee5fff}
\pessHexLine{9de327bb61c8ac47c9ad7d82b82673a563a3964bf99e6b3f81b015a2e3ce08c210998a81bd80aaa467cbba02471169714546f4928dbdf0e865e48bf63323e719fa1f2fe02a336f311dc5ee3a39f9732c7d4e3ff869f37818f8d32e699b9f100d1b92ebe7d7191595d787c9ff672c747cd623d1b66ff3b1df6ac1c0dfebd8ba21b5e10fc975a4e08f3a78585558eeb6dbebe225c08aefc8c7e1ff01504b030414}
\pessHexLine{000000080000002100fb114a5f420500001e0e00002d000000757073747265616d2f5175616e74756d416c672f5574696c2f52657369647565456e636f64696e672e6c65616ead574d6f1b3710bdf3574c51149000edc616900f3b0d50db5100038e91a6460e311c89d28eb46c57e486e4ca928bde8a02bdf5d2732e3db47fcbbfa4c38f5dad640585e35e0c49339c99f7e6cd907e94b01355aeb498e5163a93}
\pessHexLine{2ef4f7fa4fe0fb2ac333e4650a474501de6840a341bdc02c656fb1406e30834a66a8e1a8e4931ca19fee412126280d023790a1996831262f21c1927d2a0a84b3d393c1f90f83941d553657da1c36b9e002f99c258f189babac2a9031312f95b6e4c0a5ade647c52c3d95c2d63fbfe6362fc4387dc92d4fdfbf56597acc8d9830f628f98a7d0dc74272bd72458bacc244e34c184bc5a29ca84cc8196317b93010}
\pessHexLine{7291db44e9ccf83a3f867cc95423c244c9054a2b9484a9d250193a0a1cc675f41095157c8c058c5e11d44eff83ec8e1c03c62acd67e80fc63a624205a3f3510a17393621208498aaa250d786b942089da62cc9b5c89032ce129499e0926a9a9795e5ae285e2463426d5a753ef720b816369fa32542c864c904396a047255b258791fc96da52982ace6e3a6002ea961bedb5935f1b85b1547d24420aa2e3d2970}
\pessHexLine{41275b548d31171427382d501b3126927d20aedbb549b4d74affe4e271eb09c335556237d43aada1345377c03929d718d664c832e1cef4605e155694244b1ebe3b78b82c957495fadfe0f2ddf1e0e0718f1d3cdedfdfdb7f965a5c1eeeef3d4df6f71ff7a0fff449d27ff6e40a2e8f91eff529805e8ac5944facf73b706ecfae52af5b839e30c6249fa3a1a1c096769d2e1338da560eb1ae4922285535cbc1aa}
\pessHexLine{c88123ad11ef760730b6caae4adfd096ec52387326470dc9c89da0821116bc10194cb854929828eac04c63e9a65a3a8617689e87c006a8176ec26d13a0748c92f26b3bb198d1c8385daed652616d711323c66a3254743e4ce3db90761047103ae720e1106e7ffdb30bd74e9e0c02d6ca0ca9a364da836fe19c7eade91a4e9d360fe11c6e7fff0bfaf00136e8de99a6667e6bd2dcd034845076e9651f67c23156}
\pessHexLine{797203914ec9b1328f2cc3299c9a779ed69f1b14bf4067409f768325af2e7496640fed72b577bbf4f58d56251cbe2094055a18e6f41906698b07b22c532ac873c18434964b02eb3ebcc489c8380dd7171443616167414d508a90d68197dd50a39053d4a7b18623039d96775365b71b487f1934c277a8deef1a52d26e91bfd9d29bdb5c7e8bf9455044cdd1ddb23ef5bcad6f45375362b5284b174518c6175c14}
\pessHexLine{be4a9b6b3f6b237f13e030e878a8a6433f25a3a6bf51e00f6dafbb9ac8fa1f0d8edcd5ee913f1f1d7792e4c873825d83dec9718326a0bd1f9a9b753d9bb8029a9c2ff0d40d23be47ad3c46b8fdf4b7f464ceec26c6db4fffd01132df38a03d28acf38a7f493bfe06270bfd04375d3abb31f2ee34fbeed2d0dd7fc50a9ccf7904e49af600506106066964e7a6ebbbf0026e42375e809e16db89a360ee9df8ae36}
\pessHexLine{eaec5169cb3a7bd0c23781d1f18adc5c7eb80c7e3d68b8a26d75426bfaaaa516ff3e29aef9ca40a9951b123764edd57f471e1b7c8a2fd96a77395d2f8e36bb0d1e3f08f7938ea380c3650cdb8bf55ec527d9867c3ed3b1078f404416dbb5018c24f35070ebfe4668a1ab27db035ebf602153d45ba92cd0fb9036e3740519b556c8896dde503bfa2b7f74cf94c5fd7808d05f55d2dff3f40eaf83341cd4e0694d}
\pessHexLine{13e602a736fcdf00b9bbbeafe1f2f6b73f1aeeea5638b71eecb2f8b33dc82309efb61e30f15e58eff9f55a0f7146fe8d1277fce82e0d5b5bff7fb8373bb9fb69f3c28c828998da93eea6bce18c97255d69142dc5a58d8b15721209055cef827a2fd0a9736e9d8686f8312c51c89791e5f556ecb51655cf47232ee93f88cf3d929ca9fd5ca5efec5f504b030414000000080000002100f11860156a0f00004a2c}
\pessHexLine{000030000000757073747265616d2f76656e646f725f6c6963656e7365732f4c65616e5f5175616e74756d416c675f4c4943454e5345dd5a5b93dbb6157ef7af4035d3e9ee0c2d3bcea58df3a478d7895a47ebaed675339d3e402428a12609062057abfefa9e0b6e94b46b77fa568f27b124e2e0e05cbef39d030af1993f8b5e963b25dee952754e3d7be2c9bf29ebb4e9c4abf9cb42fc5976a3b407f1eae5cb}
\pessHexLine{6f1e5db41b86fef58b17fbfd7e2e699bb9b1db170d6fe55e3cc38577d7b7bfacc5627525dedcacae9677cb9bd55abcbdb9151fd6d785b8bd7e7f7b73f5e10d7e5dd05357cbf5ddedf2c70ff80d09f86a2eae54ad3b3d80726efecc6b33f3279a09b7934d235a253b31c04907655b27645789d27415af12b5b16274aa1056f5d65463895f175e143e5b693758bd19f17b219da8704b5589cd41ac55c942be02f9}
\pessHexLine{d68cdb9df85e981a3e6878ce9463abbae1582f634f142b4d7fb07abb1b84d977ca0a500916eae120e438ec8cd5ffa6fdbc9c732b869d1c046cbab51216765b7ac8db2153406d6523ae49f4891263870724ed95902549095a8019e0592fc6c0035e41ad1c6f0d061dac690a21ad0a1f1a52bac0d3e0b76357c1b2d2b4ade9bc24ffa0d8eb61c77278c3b9786b2ce9d18fb6371031c9aad1e1c147332f65464771}
\pessHexLine{e2425ff252b357b600f759f0122aa13bfe772106234a094ec7e7bc14fe892c60452b3bb955e83cdcd78de5ce2b5688fd4ed1f1c1fbb4af24d9b965f61aa309a45c68d084dce376ba4749b5aec19abdb2258abef8f6e5ef2f693b03e661c30741e3e006b03afa00dc64950b1241e44675608452832b27d2333d93cb7f35e34c5cc05afc979d5de65e87bf68937b5d8d28cb8a3c3ebc00f500da6a878a80dead76}
\pessHexLine{8e029ee28c9380dc72126a6bd8ad841484f46a8f23adb7aa56d6c272fab5268b7fc22d5a5369389aa4ac0a0ed65dd98c640a4842d1994134bad5b83bf8d1997ad8637839da109c5281f543ee91202f861f2842fed77a3b5afa1ddcd2a80c3e6e36ff825038555d7607fe0edc3136941fb5352dfc58ee64075a870481a8e81c3e294340d1378dff580b29d83c24ae981ed0cb383a26a44daf31a10c29e78fb985}
\pessHexLine{488033c0d79303e7e80527bd67f476288773b75595966238f4f9b13f1afbe90414f6f025694c38849196524077e1183101d874fe58adac0048eea56ee4a609f99fe15281688a01584a1f4a32e242403730033c1ce18d2d050f6b32ab1c06ac2d64a1a0ad17710107500fb2ed61675808d00e61ce0bf1c945df2bd8f90192a931fbcb64852b65f53d58f15e0934889b1d4700ee71de06fef45e12db2028be910e}
\pessHexLine{9dd7512a56b807463f440f63156e45eec25cd8ef74b9cbc0009c35400d80ccb4ea5e932b318ac1343e4f84020b1b1b3e8108efe63c9bbc30ac72ca41a490f5256c661a4a0a58a6b7ba835d4e7d7e8ac701a7ea49fa17e2d87cde7a18cdde7724de570dab5aa9637eaa5e5a8a14b40b1da355563507c883ee13196e03d18271d2c9565d06a76b00225bcb928a4491d5c868d413a5d03acad4c9eb6f10ca7d8d3f}
\pessHexLine{ebf1e31c88299bed170de8132ed4d2a8070a9bf88462b8f24c2448326c1b5a05bf3fa67c9125c580a86f60eb26c0b61b37801d1e3c02efa0e822cd493d9f0ab411e1f809ad085ea672f764b5c8890aa2326d8ff1be5160cc1a4cf13879f9b26a2f66f14c332f8beb7d846558a41a48406b008c0bf4c2463614477b8beb3a221f63e7ad2f300b72a3ab6428b4d3e052b290fd5df164298ad895ef017f934e8088}
\pessHexLine{bac1c50d504a909695ac4885dcc10daa75398443cd1d159690926aa47f82dd8f958fd94ae45ab9d18b0c46265190591bed061cb71c1d5579dab125bcf434f223215e2a4dea2118617ad6108f7014d7eb7234a383e46da5fd84d067133b0a944b39bded08fb2114d14764d8b3918860355b81bda5c873753e3b4de1237e1d8f1d32f0b394273720e2637bb4a9d881321b05f1049451119283d2f93e29099dfa6d}
\pessHexLine{84f86970dbd280bdb95c23e1cdd28f81e8d55cfc84b40ab77d138f1f9895588f5c5c7dac9e6d66b234cb51594195149981044208e84c2c8e78019043382530bc5e0d6099107e007d4db5d7c8353ad33d27cf3b38317e7c0eacc76eb1713207d90c87e7b555f04903b1bb372502f94935f7fd1f6e18ba2d580139d6631c9f205d82f37edcc05ab022046adf4808f4f80de8cca5d6d1379e58e47d5b4ef3231613}
\pessHexLine{593ed9f14c39276c61077d9d39e8bd44d0fd3ff0ce052c53fd8009062dc710281228e8b821ba143d9f35f31ed07510b693f78a585e5088fa6853d7c8f3a008a806e097ff0b8862ecc08e8938e089b267850433e1646802f651d855f67d83eda6e9c0e96465c42eaf5ad9480df6e667b3c3811549486edd889b1d64af73d26acaceda02fa848e46e950fbf2c4bf7097d0069b4ef98a08f0078c24b27a5a76bc20}
\pessHexLine{1c883b5c5f6d417d267953e5fc167b7445a87573b1acd1ffb11772805418d3d12983deb20a722bf1670239dfb85fa48215b9b535ce3d2783e1314a33227fe2cfe079291ab977a31ef0a88dda7211008b05e513273842c5a7008e6a022bee7cab9de494c9398770ace08f96982a88612a368dc440994233ea3325341a29c77cc90bac8aab03a6287a2fc48a7481b055f06508be685d90867d62c550f0cd5cdcaa}
\pessHexLine{7c3234a7ad5b7948c8768c4280833a709b091e3dc1f2c825481b61b311408ee208190dfcdfc48a3c6d9bb9843f8264456a85c82029b45aa5d8cbb569a027e2fa1eb0ebf5b3d8575df2494788b42dea8bea71bf016ed5704404ad9cfac6ee10ff9c1c54527d38ee247ea0321af6dc647bf2e0265169eca3b07fe7a18ec51082f641771827dc3dba6c7b84b818d228135bf72d1943b19ce9ce65b6b35503245811}
\pessHexLine{7873d6c25377001a1d1f2edb386e9802a2c00c4bd5b1f0d15d202c560a79539191090ad121a59b3f1b8f20cee8730ca953e6c6e8196490729521420b55068f89e6e48cb3432a5c81c11f1f746ab4ea12412bfadf377ee8ead9eae66ef9e67a06c9f73090bd31edfc1e48b9b37df2ecca20e04ca69c5896fc95890aada7041fca8a7acc1474eaac59119424ce7933311ed40819f8207484e24bec9a89396fe1b3}
\pessHexLine{76a56003198d920edba97c4aef97a46c0562049bbe0e6acaa063b275b2d024aadc933afc9083f924c8f2bc9e0ea084ae13ce60c9dca60a782adfd8e2d4ca3270bd6ccae57b833356aa8f328508047480ec2c1068abe778c843f44d87f3396898915828094de8dd8ebb30c4af533367fe26f2c0ad741cf2410f919a57642853757c6e11621d26b3f958366455e1bf2df63b7944665282eade425f9209055bdf81}
\pessHexLine{23f233513f85e38daa525d35b681b64e2226000bf77fc19dc79846060e430c30c3d964a26915f44ccc03ec781c7f6c98c7ee2dce9a287515445b6958cf04e068f095b90285f873e42ae3484e236b9db0dc330c3e8df6ce5c19b198ecaec8d467b42952dad4d42c1e1e6945f2e95c4c2592875b67d3bca4c0c96dd5a40a47d68db364a2d2184793b14cec548e3a818943bea566c7df0470af9a58a09b8b0f1d54}
\pessHexLine{51474e530fb051a9b1fd2589d905499c6f1c8e596436cccac6588f8eae12d3c71d8f07394cf536f9f4f9bf69cd3ccd2235b38061114c5dab70fbc8eb5766c045f1f686eacbc670538669bba5f60ecb08a9e64628074e558a2f82300d3297f88d985df08014ac185ba22df47414f8079f21d491a9075566104fc01b0d62d5565abe573aee3dfc5dc077008581803884c58c475786907360ca9ddd08a1e1fd851a}
\pessHexLine{d397708d215b9c9b454683532f65ef71a6ef3f824e3e86f9e110b441e3224d9d7c9b6ad56fa3f6b74758d01df8044b3ab9140abf69f17a1ab5012b03ef28e180de15b1e9c049edc97c366453f09baf06674a005bea8f7371a51db54e78695b8b8fc03fc12e87980451d5cd811b58eabcb1c54a30405ea4e6254dc18ae4309ffb2ea97a81bae2d0e0b845cd9fc6f1e5c4b99738d702c89f2dd662b99e891f17eb}
\pessHexLine{e53a18f7e3f2eee79b0f77e2e3e2f676b1ba5b5eafc5cd6d7e2d7ff3562c56bf8abf2c5757407734df003fe074d4a59368c2952a1b93a60ca239a90c38758026974c450d913d855830e6ddf2eedd7501565f3d5faedede2e573f5dff72bdba2bc42fd7b76f7e062d173f2edf2def7ea5107abbbc5b5daff9f5818597f17e710b0efbf06e712bde7fb87d7fb3bee66acbb7850dde2c80fe3d6caae9d6816e66b8}
\pessHexLine{2b9c860b78ce9ade6aa4e774e01aa20b1fa1f84b889bcd4b79dae81c70223c6e806bed08d99d29756c9319d4fd3d2b4d63f38bd6d3669663ef4f73f81c4c8a8bde69b9d10d5d9e2fb1f20aa03fdd407ab00cf8aaa16127e8089d76366a0937591040433e32e8d4b6d1c0be4a7559c4dbee6232ca8d939fcfc6fb0513059ce9377a43848e94dbe23c22de5b842d077c03c1d1edf8f9fc60f49c940f1cca049735}
\pessHexLine{9a36f6130172ad6ce5763ac3c7d5e19580f47280eb15dead67b7cf9050406cf92a01090ccf74f142ce0b0d088d3337d01bc7d596efccb18ac75a8db7c6c78d2e59738c1833f237baf3cecc70359f185c3c79271eb4c263378603766b4cb5d74d3e3bfc0445d9f4bdc4292172821115afa56e46cbd54836f5d825724345f0cc9b20780b80c19bdb8337560e0207e31009faf120cecb88c37459dd6bba24adfdeb}
\pessHexLine{1b9001de08e1e5062f9e33e0fbb958945813d00a017971e7452ad459527cdc21759fa6ebf165e193d76d8185963b63780a4a93cec9653bcd5c81b7d58af004a08e34945da9f8103d8f413dfa1d28ee54dbe1ab256920c6666d82eec26c1a3f8522def2026107992f5fb5c079305f7c7fa5dde4ba071a8c9fcd1e3b216e25a3c1c89e99e0743e7aa3a56bb2db90c8b9fdb5080d71fdd708a40946495f623ae916}
\pessHexLine{25217a9a146561e067c2d833e99af119139ef39d6c5347db54aa867685570033aece8ccea56d098902b98e564ce93c5a9b6ecbfce4183019ba726c5679885a9cce8d37074f36d2810e688164d348e6f7593466b431eac2017cbdbac2ba7aee3538fa7df1fe3d3cb2fcfb6b74214d0b00510ffef585fcd53dfc8d54d9c7bb247cbdee0b1714fe358ae93421d06a035963a10d1fc254a3489d7cad555339010502}
\pessHexLine{929d417f83b7940a2273f68f7fce52938293095fed0e219808557dd79775d273717165ba3fc4f705b21c0dc27f7729a85ba736d501bd8048008a1ff5f0dd4156b6b3bb59cc1577003c7f8817a1d4d4b3028013b0b0717841c54ffb396940717a96e306a20c192bb75d4433fb508cc3d5ea46a55756e8863468e270e10c94a3c13562f00c6bc5f4e6d3bffc826a42e0e9781fef2d17ee5de378260d39a42d7778}
\pessHexLine{63cdc1902e135fbd7cf59df82ba8f34ec99e7ef31151650dd234568afced4f71810fc4172c2f7f4011a1f9c0ace75ae567e581b3ebcef79c8483317c229fc95a7cb3a1d1989ccce742d4ca21c4f6e7de2f7d07447db5be7e0e2ad3922fa1e38f110dff82d9b37c2439b157500fdf57c81e788c6eff8f5c3bb06c32db5aa9890a21a289c34080c0d1baed08d105f51f6a4077fc1a9f1f8d2472ee4ecf357ff61f}
\pessHexLine{504b030414000000080000002100be5fc31988450000b64f010036000000757073747265616d2f76656e646f725f6c6963656e7365732f4c65616e5f5175616e74756d416c675f4d414e49464553542e6a736f6ebd7d6b735cc991dd77ff0a863eef12f57ec89fa8598d2caf2851c391b5618743919599356c0944731bc03cecf07ff7c906f8981179711bbccd91342281aeec7bb3aa32cfa9cac7fffd2f4f9e}
\pessHexLine{fceacd61ff77e59b5ffdfac9affea074f5af7fbea5ab9bdbd7cf2ebffbd5bfd8ef6f0f97f6bb5737376fae7f7d71f1ddeee6d5ed78cafbd7177fbe15c59037171f1d874fbcde1dc546692df4a9214aecc9d7a8a165a725f4118aa699997986e4efc6ed0fbbef765774f9b79bfdfe925fd1eeca645ce22bf0a4dfebe1c2fe987efd7d7a1ae3d3fb31aff7727ba9d7f8e0ffc25ff183f70ff3f4abfdeb37fb2bbd}
\pessHexLine{bab97efa1bc83dfcf4071a7af9db2bdecbeeeaee593f39e0f829150cbcf91ddd2824d0f58e4f1df3d9dffad5feeae6b0bfbcb49fed0f87fd0f2a8f97f0e2006561be1f2de0e56bbabc3c71f8bfed0e373fbd15f2a8b12f0e2a3bc60f4e1cfdf5ede5e58b4b627d8ddf3f3dfeec73249c38d6fefdf28d9eba64fe7c3b76372f0e3b6ca0ddf7a7bef1374a97bbff4337bbfdd5c923aff7b7073e59432f7fa03727}
\pessHexLine{0ef9ebeea08f55ea5ff707b1b5747d838fffc7fef0c8e1efd6f3239efe17221efb103ff1e58e5fbedacd47a9e0dda6fafbed15db743ffd8aae582f2f1f33f79f90086bf1dd815e6f22ecf142fea71ef6dfeaf5a3b4f4a72bdde449dec9f903fdb4bffdbc47797e7b79b37b9c35fcb9a0c7eed89f4b79793bee5eea51621eb9f84f9bd3af7607bedd3df06193fe1c1fbf7c8a5f0047dcbc7afdf499fc7dbf83e5}
\pessHexLine{5fa9a90511a70f7ca187d7b7372b76e34706af1df035de6aa787873f7e7d67320fb7bcee793ef4f92f5ed1b56e301ef30e3074b36612fe79f89fdee8816ef687c78c7df1ea270037ba7cd4d8756eeae3838f9efc1bfd6e777da38f7af297fa1a1fdef12a959da2a2a3f85306bc0470bdd4e30b615bde60d5ad7a2673afa74efd71cc1131affef4496f62034e5912c701274fe5c3c0e2dff52193fb7324b8ce14}
\pessHexLine{fd628c7196d3be659d2e7f3168e536f9c5a895cbfb17a3cc819c32e0a39f3d1c55039d32ef6ff10c57df3dfdedf79f7afe8f7cf8df7757b2f6b36fbdcf8bfd271cfe47c6bc7c456f563ff9cbdb376ff687e567ffea92ae8f4bfee9d175acfcec9f0ec49798a8dd77d8beb7073d69d8ca0fff0fbabc7de0b37766717969befdf0bfe99b9b577793f9952968cd877f7cb32cd3b6f402fdffd9c71e56eff1636fdf}
\pessHexLine{e58ffbc3eb873ffd9ec402e5efaf3e69ba3e35e821e7fd8971ffb6a3eff657a77dd743b8e7e3c31efee85fae763774f869d10a7e74c0490ff476d0378a0dae3fae1eb0f8c13b7cfdf4fe774f7ffb7aa8d849d0aa77f9e4e0a3c1bbde3df85e9f14b06a763f397ad566fcd4e853067da39706064e1cf5522f954fd4cdba8f8eddaa095b67339fd3e178e0b9fca1074dcabd9d5efdc175fb6e11efbcfdd0cb9b75}
\pessHexLine{c6f1ee7366eeec844a65c5875f3ca4bd6ff5ea7a7f58f1e5f71ffc4a0f37bbb97be0cbef3ffc5c6f48e886567c76f123f716e29ec4bee3a447d7f39881cb647679f02943ee8eae9f3edf89d8d22280fe1f1f3dfe11035f1c74ee7e7cfc17df8d7fc4c097b7f3b3bef86efc2306fe7527a72d89bb71a78c588d047e31ee0f4af394cf2f12ac4f8d390d777c72f4123f7d70f073e2c3fe71634f19f4c139fdd33f}
\pessHexLine{d283346561f4e77efd69c3e6eeea4e4f8fb242efc79f32eaa5fee7ad5ef1291a5afca85d3f3c1339e8f5c71efef7571f1dfe8e4e5e3f7dfeec2fb0a772445e4f7fb7932bfd093bf1ebcbdd9bd3c71988a3c3ee1a3f79763cfad39b8fbab2f5623e75cbb55ec2d2d4ae96f2b8b1979f5a1c0f8cfde4b1fc03e39edbdd311dfe34e7b53e62f8ddce7dfaecf2cd2b40d4c70bf80c8dbfd87dbfbf79dcdafb8c6f3d}
\pessHexLine{5e033f7ad1df8d7ee442bd1bfcd819fbd4fdf5a786fdb76f5ebebb76fffd151f4e5d9fc7f1879d7ca7a7afd10fc67efa266ec5e0c7ccb30dff8a0e002577421e3574c9353d3cfaf31efbe58dbe79d4c0bfee0fff78d4541d879f3ae63136ef6ee03f4585bc5b9e8fd7dc82d0c78b7af43b1eef273f7d51ba34f4dd633f7609fe77b0a5c78e7d77b56a68e3b1634fb58e3f1bfcd805f056c089c3be51be3d1c0c}
\pessHexLine{a2fd667ffbd173f107475f1ffde86310d0cf453c466def473f76c6df4b7884d979f9e67277ea17da1dc8a3b4f5edb7ff7eb2a13a8e813d50beb9fa38665e1a79ea8cd89893edef71d01e7cf3d9a798edd2c83f7daf8779b9ffc168919cfec56f879f38ec715ff698ad6de35ede8e9b033d463b7fb96258f0db1b3d71dc7fd881db3184f3f4712f6fe8bb35af788ca5c1fee13b2efc8cf9f63500fd8dbe23156f}
\pessHexLine{af4b8e12371178f844c8c5c992ee3cdb8bdbeb57b2ffe16a03896fcf6bb750dc11286fa5b497c725bb76573f2cce1eeb1463bd4ee256721e50ff9fbffe16b6ea073d7c78377cc298873ff99c6e5ee96bb29b758bbbfa4661a01e4222bf1c778c10f91a06637fb83e69e4c31fbe27bdf7c14b9f3c66fdf8a8df5f1d5fe633473f72d809b3f5f391ab3f7fe2839dfc400f7f6e296ee2171fbddbd6f7a7d09f3e75}
\pessHexLine{fdf8a81327f07ed41fe034b1074efdb213bfe58f7b0bdf3971d071c79c3ae66465bfc7da270c59bd48de8db85bef6b2cf647869da884d5f6e9fef3dfd2eef2c405f091cffde56677099abbbf7cc7331702848f1f7e1fb2b208bdef3e7b24bd3f7eead75f835d026fdeed9c638cd6d3676fdee847b9d3a706bca0dd61fdc71ffce4829bf8f083c7d8fdc5888a0f3efda9dfc216bdbdf37a5895f6e1af773faa1c}
\pessHexLine{afc7de1ed97ee07c4f1c780c403e79f4f19cf5e927ce3b3f3de013c16a1f19f0a94f61f7eee456df650fe153fffb98f70418a25798af5f3ff9d5b337c4aff45fc35377971265d1607fbba1c3777af3c9fca9fcf6c373f761f6d4ff3dfedb64c0a5dbe0f7cf73f13ec4eee223794d4f4df6fd5b58ead89beb9b83d2ebbf5dbfa2908b89ca61f41c5d8952aa4f29954023ccd8736823e990a92ca2b5cc5c1dab6b}
\pessHexLine{d486d3945369b1b9deda7be1f6822a6711fd1a2f730c11f8f5934997d77afcf9fffb975394731fb77ef136e6fde218a0f0b07ebccbd9c53e87eb75f88857f0da9b77dd8f164bca5239492b997b17a7e46af77d486bd1f7984a5fd20fb11b93b4f75ec6e81855880385127b489143e8b197d242ae2553082547e1d8754625f64e277f543f3787db6dd4f398c55467281e0a194552ae3c7accc40513de5b74398d}
\pessHexLine{2499924cd1e82abbec7ad254a8e2652b659f9794b59de8732ca6f747ab176f4f691fd6968c19a9c5da679fce259fdd28c957aa4952c54ea9939a63afda4ae3e267701abd24cd61f6e8a82c686b3bd167d6d67df2e3c3ca8a9d444b1bb1643ffdd099679b93a7920f65f4d09d9fdc5d6bd87e43d3f4ea135ec6c7e8532e5a1794b59de8332bebee9aed4155694e2c7390837dea5a63081c5d77b0b223380a6e44}
\pessHexLine{58aeea9d500f7831290503986ad0ec66675a50d576a2cfa1aa23687cabb015ae2f8f966a0f81a84c2d3dfa3294265641f198eb9a47151e2e0f3f5ba7918a0a45aebe5b9e74887d414f1e5e60e69661cf67c7e7a3c3dfa9519f5e1a168f97002b5648ea6c7ed068945ccf4e359214cd7456d37ea7a677f9bb6b1445b34698da0ccbdae2ecb5abf8993c979cf37405fb24315e851a5e4e824ae92241e0c3b272cf}
\pessHexLine{4b186133d1e758503fcb34beb84b2279505b2ef59c7c7285530c35c59a95f00eb173719d9d7700117904f2e23bf7816d83f7204d034b2e85b1e404b7137d766d3dac274a98656a61ce196348032010c0c65718619e1c8696994215c96d869612f65e72cc51b5335e9bc312b2da4cf439f4f43607fd61150d02f69c0db6c9b3a7660f5c614d87f79d9216988d32ab8c81e500448d0f6907dc7675cc2c39c6b4a4}
\pessHexLine{222059181e9fbb93342bf6d380d59e3dc0d9654ed325f5a1d55ce628b0662c067b6b2dde9bca423aab85fa4576d1c35b2ed43cb31f1dde796a0a41612160a707f952c8b93152007c9f254ea721481ee2462eb0f5dde34de3d296db4cf43996d28741870f6aa9c5c1ca9979f0eca2f63a34a831fe031fc70e9e3a085c5f28357a0784a363c4989df468db65c98c6f27fa3c5aba3f6c7b584781dbc08ac752cf4c}
\pessHexLine{beb9a6419dcf353b37590d3114298175146d0c62564a0db58d1606a860eb4b3b6e3bd1e7d0d131a3f26168d97a609e35c884fdac054febe08e5a8ae2661d6de604a601a054618874d69a4a76c173683e88ba2514be9de873a8e767e5315610610a714601aa8ba5e34159f1a79e40ec4118f2f49105cb3f83a7ba4aec608247c5ab366c90d140d596a0a5070af053a64ee0a2e15c0776657603e8112b6a36f131}
\pessHexLine{b45ca7774db26fda42f691c09d63325c7056c36d476b171f54027958537025a258e58d724940e2236aee3c43cc2d819f0ab8aa03208c4c19dad3360740a1c404df1493f092a67225d86c2ef807168761b145fd70a343851e6aa390b875e925a466a40e483f600648a33aa78dbe88a6de71bb55fb2f75d74324ccbd3a9e94613c29f5e4806302f60e18acda519a2372a1b4529ac2d862a7340f44d4178f0cb613}
\pessHexLine{7d96fdf70b75ad5a5b8d4bc0f426ccf6083ef6565c0313f5b027be4e0666f230c86cce9c413ca2518aa4335502b907bd5f72789b893e9fb6de17b35961d89d4b2dc367d32870d8986e972853cade13883c7060ce760c999a773c7af6b556aec0a3a27d60c52c19f6cd449f4d55ef0e0ede5e375d7c58b8e761edf1a88db490c24f2507f4334a153b7f4bb5c4da332c4ccd12829d7837d7618a0956da77d8af16}
\pessHexLine{3bf182f6b613fd05b5771f1abde2546f8255988f9f4ce0371495422170973206180751b4f349d8e5a166a4eda444244a4e8622c18d964ef53613fde514b7e2cc98fcc83971c1831a0dcc59e03247893162fabd8eccd844deb7c84daaeb3d82a3b0865c012ad98fa533e3cd449f59616f0b153dacad9e1bc55a26605116c7d4bcba0c9eec14f8725032de56bace0064a05d661b2c990ba8ee00f490b40857a7fd}
\pessHexLine{172ed201acb491c79800e94062b07211788cc2a820cbea04108f00597500719466e4ba339f1f5cbc0d1c3e7181654f3d764998579011ad5a34c9689d93a398a12d206ef0e1340620d3a8ae250352b03720bc292f21fce6340ac0bb544d5cfd241ffc883e15e9151b7474309ee23af9dcead0681e4318fe8263f394397d4195dde78b3f6cbf5a2b98e21642e43e8a078e0554050bc6a6f03d8e4a132bb0fbce12}
\pessHexLine{f22c536a8b80a4c903927a724b0b6c3bd167db8eefd4f561f9b415e468d81d4ab1f349a9a376acb11a23b51a4272194c0526c6fb98150b807b015dae116893c17032ecf622c72650682ae00a605625814a8501a2edba2f1eb49a6222308d922a140b12500044121814dc017c6529f90b2eb1130e258a1b541db092b79bbc6687e330c72554505f00a5d4040bc4f919b8850ed66430a0e14d394ceca4b67452ea}
\pessHexLine{6b81710793ac76bd01380b48dfab33a60d6f69375e115b11cb2e083ec2d8bc58870ebb56a0566ce72fa8b0f745f156ec4b0fd0a4b1b1578b3860fc1c530f1343f05fa02e754615ec9de0a4534a29c45460c401e033b8655d0264db893edbbe5c458eb8b70ecb5e822b13fbad8ea03227d8af83efe212ede20546bd34d7c4751978ed407506c994e1099616d576a2cfa6a2f5188231d72159104b2157139e39c3}
\pessHexLine{d4baec01bae1b5149e3d0df5216780a4eeb1e1849d94984399aef212e51e3cb4db013b1056f1d1453f7ad5090c0f33175cc53ac27786aa9af089a440a6c9a56e27ad7182739f63f3bd4df07ef86e02e0a94ec71e9634c0b0f2680053408fa97ad7136c09ac85d9dec624a3168fb702ce9aa2a917fc79492f9b89de60fdbcabec78f1ae14e4c57de58e536c7874ea33dc181c9b4b53604a2bdea247fc3cc36cc0}
\pessHexLine{9844b27533edc6472b6165588dee3e5d2e8c5f2f59a4cd449f575d2bee71f2c820af85cc7214a050aa2d88dd71f12c30211d68bb142d06d40136b12fa621079fcdc983292fdde36c26fa4c4afa2080730522e8b0a199431d3180a2f519dbec00e92dd41aba03554ba996d66a6d3021b1e53e2b8074ed23656a71e9b8663bd1e751d40a0a038009cb19dd80a1b0ab13588a3a7a8a33943107d85a0099f53538ab}
\pessHexLine{7fcfd9dbad70b259b715b17849b19de84d95731fb7bfe298cf7bf81c00c93212892fbd77093df0319602dc4133fe0adf55a5321c3370601bf03f703b2118465c22c49b89de4835d7171f16d659617c0055468e94ec12d77910d0e052ad16ad5a5d82e90071c5620fcd0583c5bd4d07a8970d763b86ab5e323e9b89de52371f96b53d515705742df968a7d9c5c02fd813804b87e38189c8b1030082af097c36f0}
\pessHexLine{1e4cadaf5172eb923a786aa4a510b3ed449f5157ef8ae7aec08fb3e46a30b8b75843230faa3033a658a84ce2142bbc3467d2000c1c356a972a5eec1618af33fcd2950da034608fcf8183cf79ce040e3db4c25d512fa36966e80a363b627991021e117064c8ddcd5c46dd94bc7d5c536f0b12ae38aac3fc01c7e1c12d0a0c400fb414af5f03e00c60f150ca796082dd74d81432180898b903d0682975918e845c}
\pessHexLine{9d06c06711d0306ac2a3e40e04141970b10500fae66acc32c463423c084bef89c909631dc67e7e35bdadccb5e644b376bc6de94a4e6d4784e4ec782cc12b4fed138e992dd44b7be4c45014d685b1f989d534675952d376a2cfb6f14eb8812f01cca0ba864d9569c6915d6d5454c545bbdea5d92b155f42a80564cd2caf1d9f4c9d808425f9b964a136137d3645fdac34f6c3ca9a1cd44ee5ec8427631d043004}
\pessHexLine{989ea09870c57618c197965c955041bf18fb03dba864eb1ae4ed647b4159db893e9bb2de95bc5e11b3a8d5c32e258b6c2a40bcb015a904837b713a4bf9705d4b037d256ad9c3b68b035a1ebe786d3d972563be9de8cd14b5de7ac78967553c30e6588a1f25908357eb39ebf04a80339a7b0dd9825644ba0a538249769e2ca4b0d0e23dde56a237d3cbcf2af5af0843800fb3e88ad96a8aa9f85a0a51b2c7260b}
\pessHexLine{2b8f3e8391a69458aa076148c03b03330dc7062800b0b074a5b299e8cd94f34157828bfb8cd015874980b9a4445372c744b31d8aa5047230318b5a4b4fd9d884023abbd63508398b5d2d803fb12ebbb5ed446fa7a21fe8cd692032924828338f9c29610b1814eed5ceee030fa0e1e45d2f9871a50ec4e747cb769e9f41d163d6a44bdc643bd1dbeae7987ab682d1c6ee3984987c1752d6e24a9598e045248d31}
\pessHexLine{7cb5f3db16c126801fe3981664c2802c3ea60c87bd6491b713bdad66d65b9e590687413a24b619ece0d40e5559ddf06d14ef260089e43ab807379bc02c78fcae5721bc012f5e4f6e277a5be5ac87d246b52656b634d08381d7a96a0182309ae978d5986b693db51961316051015e44604db10faacf69cec595b395e86d9573222c84ebcdc92ea17bf791671f309658f796c75b87cba0a71cc41b4d056f054ae9}
\pessHexLine{a0b732920480e2d49c2c2d1fd8e3047fde2de650e0d053c8764f06276eb117ae15024903db4f236bb688cf397d0485c51725c9697b4eb62e0073ce80752fcd8e2882e630c0e39ba43845b1d4bd72b194de12ed7459639a99603e9a00ccb9d0601d9654b299e80d168d35c25941b27cb028fe31b3c21f748ba3028377aee7a01a6a9d094c9e744aefb5552013026ac56a823125ea736981502e9228b9e0413409}
\pessHexLine{2c7f8c0249c64df1bfcc031ebcf94c8eb16c52291ec82fd941510a1e5f17b75c203f4f47597f9de15d04a8f7dd59366461cce304c2f7b139bc16d057f3bd0185146c28d61c831b00b62289f12e35ca122ade4ef4068be517fab92b85f1b0768abd4075b090a1c9c4845a642c08a2af3e8032764ba7677275467600fddd01b9264b86c0b250bf7447bf9de8edb5b3de7bcbe8a3563b22f659b999b328ce252ada}
\pessHexLine{2b6c60999d3c66bb486d99b01393e57c0b47e10926b998afb39de8ed1574c2210fcb08be35c3a74695195e036431e490005f253bad038bbde724a2111fb028a23c0055a4281cdb52aae576a2b7d7d009071633739cb1654bf00f6cd1d66a363a6620d45cd55537075b058063708352f2da4271a98373c3e62e9eec6c267a7b0d1debc93c8c0067e8a565c18c16cf55541c5bfc13e67374988b90b5ebf01d9e0a}
\pessHexLine{a6024f3d2cb28c01706788831783de3713bdb97256e47b73e5222e94144a8be2ad2578986d78f862c96cd9ec2986d65b9f5c9af7f0f298f49080fc6a811d5dcac9d94cf4e3f57238ba28f8f177ddda2e8eadc9d6e4e3966c194a3e384c5406fd9903c0ace1fffb700ee846abdd69c25060ddcf69b70e13c868c6d02d7d6de9986233d19b2ac67aeaad3816cd9901ebfa60cc1c87d95d03a5292582f7b45400f4}
\pessHexLine{47f59d323c4b68a9028d00d58311d94b6119d4451cb895e84df5f261ffc03540b0aa05325303bc28b086b09b6429c582cd5ee15d875a4c7471605cd20b174067a091449a5bf5ba1443160b1c77831870ec986a2ccdf29439138b59921c9b058186188a809eb1dd3d8269c9c4866bf3531bea349cfc11f51c5b25ae38199d562f89668f8c951e7aadaee4c1c30ebd81586b1c033897036c40ea78bdd89a72ca3e}
\pessHexLine{4fbbdc9c4b8737db89de74dddcb7855ce19b52943808ff0c05f19d1a3d59a28f073ce38a6504bfe161342c347f24aed50e2da77ab20a3fb52d9e6b6d26faf355f3ae7edfc55df7e487cf2480d863c929d2c83002c583dc1cdf05e4d98fa23e9704bb382c83cc53f07891082c17b1fcc1aa69492fdb89de522f77dde12edeb5ae5bc11b1854b08cca308b761d0294e1ba1dbeb508c43f420026490948ac584528}
\pessHexLine{dfd93263e68871804e82362df186cd446fafa235113e2e0c4fadc2b3a6d2cdf802adc39dd481771aa239852116f75ead94437198ed9066812d49f8bfb418e1b395e82d15736ce3ba02d658a67de2296d146e8cd96bd922dc434df02a0e76c0911aefc9cef5e0873d3b8162d722301e8b35eeb613bd815eeeee7d4f60e01e0b3bf9ec15f8bd0407f398638c245c3467ab05654771560daa64274aa57bc53bd965}
\pessHexLine{3f40fe7225aded447fbe628e6d0f2fdeb7e75d71f0377207ef2ba080420de6b2831933805ab6da16e0797136cba5579d56508b3d1c2f7874b7bb820990b6145db199e8cd14f3e39b156b05f4a4159ace071e64a5f53804f5059035355faa0e212b8bd63cb8dff4dae710fc130b96bf46c94b5798db89fe7c95d861f9dada991318177cb77a4c59ecf096bd58e18ad2dc00e65260550a06bb6a950ea3a92ea446}
\pessHexLine{0ea6b2c26184c570eeed446fa49295f045ca4c78929eac8a89150b02569f59584a75c0156006b3171097122cde41b1ea7dec406996658a0db0747fb09de88d54f2613bed155c803aa88cb414fd7419e06a52d33953a602ceebe3282d0430e00052045732b323b67b291ffa049c5d72cedb89de4833ef6bcabdeb85b106d6d91b50057df4b144ee553cf7449c41f1a882d1805d06ce295bfd97c065c4da8b95da}
\pessHexLine{6d65726d8bb06e2bd1db2be8d418ee5ce104b2cb01e4a5c7012a839fc489ad00c055e15c3a7c295938636dd12a7871308ee846e9999663b83712bdb98edeb6665da11f6998b89966a840a0a517ae98d708b3688707012e068602ab3f687791fc90d68b1d765bd937c769c9496d277a73fd9c945a63178b34dc68e42dc9af91950c2816c9d95baf755859b7e02783efe438c104016be1681b803d60885bac9e1a}
\pessHexLine{b4c26fb749c5e22602fc381689c24125d0c951a351a990c2c44a03edd40ede10247a4b844fd0df8667353fd7d08ae30829a07cbd7aec7c69017c86c915101db5342120582c71b81cad920666159f88d9b2d6194c073b64e92e6a3bd11b2d9cfbb6b5ebef7969605d58d82193e5f98e64d50a00c89ce2171c7b97e62b3babe42d5459829dc7c152d0b1666e5d5a32db89de583927ed297500aba371892dc7260c}
\pessHexLine{3763f5a74382572e013f17188f4014754657fc08d8183dc08260e61b80de6275a1ad446faca06f747725fae38a132d3c34205a124059c29401a50d662fc02c2900f60bde2f5aa1ee184b9e40ba661c46f0bd46163796b8d476a2b755ce8a3c07d70a567065cbf37099eaacd9d2c653a138eb983db439ad7a696c8d8303a27756a9536c9a73ee4bc1014e938763b650343026ef5c52029b344d05ab5be993b046}
\pessHexLine{2b7a126b4ad27d228231524bd7e24471432b7c57cfe0e2fe7717bf7d3d54acd2fe7ad3933bde9d8274edf03fa9b631e05f2d252627f0e6a2a9d6d99bb3cc6858cee4b44ebcd7ec78e51a170bc26d27faf317cf271575bce5bcdead334315fe35aa108c04006d64e0ffe6bd9de576a9565e45a9caac3dc5167a90c2434bc022e1a29d465eda699667956de171f7d510a0b7ea005a9378a9056c5db08873f358d5}
\pessHexLine{f673b50de7facc4017c394fb2516d57a98d8ddf03d27f660cb9d472d30b27a7c5ca1d8acbe7bf6662bd801de069a1c1a6cef20b17bed3cf2a2a2b6127dc655b5fe8450459ba5665899e96c2420825063de47e7025868e9c17d586c481b13bebb8f2175a663c2becb652c79b698b900237becb030ad7e6eb48487118787fd1298698616f16d76611cab57c980deb092da12e13df21758522b48ab1bd9ce22464f}
\pessHexLine{02b380c76bcd5a9e8cd42debae17e8276009cc1a2d2ccd6e25eb140bd06fb5ccc5026fdb89de7c257da39716bdbe4a439a62f0255a859f02230bf03f6592566ad5728040a41cb90172107802f14ecb7d1d0cd6c0a2a52f96aad94ef4e61a7aa997ba92d30712ebccc05618165bcb8ab686d13bb1c7ff7201618851740eb5c2e5d3a53132b64c9f7656cc7db14e7c9236538bcee26c7d940493d42ac85c12606a}
\pessHexLine{b508d5c916e69f5c751e90c375019ca4d4271013e572b62db6a61f4af396683872c6cc02bd59e1a74171184bc5cc6a04a0c35f3d505163c0b9c61584725834b19d042ef643d94af486cb66aca949536b0723b482c1d94964f2655a062b5ba65c124c6a9e22561145c4895a67aad6311450d8496f8b0e7e3bd19b29e5942b61321c1bc2b4e88f50052865569701d686459b750095d8540783684e677113f0b7c0}
\pessHexLine{483aadac5fa0c5b2915b89fe7cc53ca7c377bb55082753cfc3d75647e61af0d81d0f07842178f49cc1b0d9e1f1b0d305880d2bdd52f5f1c034ec841d2fbb74da6c215ce463d102070d9d58388e557872c09a768c04a833c1e07dc433c410bd074e48c9c28fe1c52a6d6854d65e4a24d8b81e0637abaf0d8f00a42f783ef0461ad5720693b7883ce0900a870ba7cb40b223e60a1803c8b3b43a3613fdf9abe33e}
\pessHexLine{9262a5525a1a0e2cc08102e18962f62e5a2c67b3c29ef3d8d94e63350ccfc492602f43698060a56aa39f37c8f8e715b299e8cd9472c251a02bceb689255b487076dd64e53f25d6d6e1720b81dd4c4734014db171a29b98e666b51e2dfc2abb2572b09de8cf57ccfa34a902badb4a75d5d2bbc41aaf3838468799ac75c0d48d08609159b10b1ccd56464a5d7deb0c6269a5c2972ec33713fdf90a797973c2d56f}
\pessHexLine{b65a6da2e06fa0bcd3676a9835a086daedbc3bfb34722a95a66502f5044a3cecba1aeee098beb29879b89de8ad7462179cd687654dd33f6657ac6877d0500d3bd8298b6bcdcedc0068c57b2d94a958638868afe0ab9b4010097491531eb4185bedec824eab5affcc011944c5b1b1809467b31623de4a55b0387c6715fb4e00fe6cc5e3409db6743c777a79b10a9b786b7981a5ed4142e092e1069b2595266650}
\pessHexLine{b952672c62bdae60faa45a974c6ea947ae6c55a60050dd621ed056a23f7fa97cab57d7fbc3dafd539a55b90100cff006c30ee280b467f16158188cb340e2680bbe6505fd877504900032216b110558b574aeb79de8cd94f2951e6e8e9256ec9f60b7686cbd2a8e77b021768ed639aefa11a295806ac014091339ab75945520716610c1d2adf67b5cec4527a5d8ad2edebae79ec082b06f32e01e4bcc0546375a}
\pessHexLine{49892cd54ea08162295bad3cdb4c1976b76db87feef5f25c6f48e88656301fd0600196a492740c2c69ce602c09f6c062cc129167e709ba2b701b73f4697905e46b51ad3fdffbffcc7c3613bdd57a59c18eb1b741d0877ae9d1db1369a7802d0f1c552cf124b766719ab54c78d86287be92ad24b5efd6ff642956623bd19faf8efbeb94fb9aadefca921ec3d656d89859e2c04c364b920cbd83c3e33d42827dd0}
\pessHexLine{10ac5c91dddd33c0299045b7bb10c940ec9c22c850e745dcb299e8b329e984daadae89591518c4e41bc518b0f969526bd3c20ec96ab4db7db4559d71ae53f156284272b752c0c32f9647da4ef4b914b5c2f6c411426e5639cd0384479a19e802fc4583b3cad73d3929beb4e660336b0072875fae9ead8806cfc5e224db89de5c3d770db22f9eef448c54d2cd61b7e2b2175c3fd5a416fa221dbba45b2838e67b}
\pessHexLine{74bbf0a0d113c7e3056db2bee298e42a5a3858b73803afb498f15200e4ba935a00888bf50450e761ba419c2c44c50325b345ba31b07274d0275bcf2b6cb7de67747d43f7b5a4aa35a5db180a195626b3626380f4b55044b902ee5b62ca0052c3ae50eecdd2e5c84b0af80d11a61cc8a02d966edb4af4b9d6d38b83cedd8fabd753859dd566b96396f1de5a1d866a31f9300f39c098029918df8003ca5637333a}
\pessHexLine{32ec343c94c043c662d4f156a2cfabab1598b1266b6d03f33a93cb6245c5e182a23588b5e6232ec1c0fa39615e6a680d30c7476ba2a0d96307a6b61487bc9de87329e9e5ed3c654199bd75195615343a90543b27556c1bc9238226b492411f43e299848351c9a1560f7f1a34861d593addd94ef47975b5a60a8cc50462e2614982d5290c9de798519972021769d3fc76b33ee2b10a01fea4a104d4d8a60c476e}
\pessHexLine{b10acc56a2cfa5a4bfee640dbaf4204dbd022147a7711a279b707914b1276225f6ed58180ae087f0af42d9579f4a0a77dde1ca62a9e9ed449f4947ab8a4fb9d1a6d15719bdd5def00a6154b0f2e4c09f5a70d60fd59a604ecd5526a6d818167c76f46e719b6d277a73ed9c16cc8da983eb99ccc379ab78e42cde1cb4cb3b2b166591350536235a98be4f31eb04cb1f3181ec3bf8205ec295db89de5c477f509a}
\pessHexLine{2bae6c828550632354b5f23fcd67b5aa09b97a1abe52c236304f6ce5fbe17a8ab748a47e6419e0a373b1ecdd76a237d7cdfae26ed9ca018cc62d59e00337b60619b00f53015c2ac3a344e01509d82515889ca375cbed56c4cc7766ea8bc7445b89de5e3f8f4809b01c5e3c614bb900f0590d553b3def194c8ba3f50f2e73481cc03256480a56162f03bb9a2c3f73e862b18fed449f5153ab6b9496e9605847f7}
\pessHexLine{560cc8c1720294b8e66675a376712a4651ab0a667b02e1cc503d3e15c4e5c97e2ee63c36c71e8c4cc398b94227becc1c422a04fee7c0e52cb4a21cafcd636c695a5ce208d6fe934072b99e91babdd7d373e2c37e4d29d716817fa126d80e9f815c284fa018bcc9acd9e1f985181a6a56ee503ddeb41fd3c4053c9e64b917ea76a2cfb79ed628888d95f7d98b089611352bf8e163095848a1d5d0c951c512f29d}
\pessHexLine{529451e3809165b543e6505a5f54d056a23757d0376a3764c77c818b3fd2ba3a440d7e578ffd56daf456a143c0b4fa9c020e31a23558c673833904eb106ec9c13d28f845aeb612d262e4d776a2cfaaa91396155976158c0e0dead246850f4f9c8081532be0a2cab96275d40c6c4323b89c017c8a44009b0974b8d8eb743bd1e754d68a9d374b71f90861fac4a26fc0bd0956bd54276207b15e63cc16ec6ecde5}
\pessHexLine{1b2c0bc8680bd6b8032462f1f06d3bd16750d1dc5dddd9f053cebc057ea6daed1af708daee13567f19b028e99859d492b59a6c96547364ab35f5d12d5a52ad8dee62a3e1ed449f51572b346467182d14bb2c1e408095a76b6051be470e767d6ff97da1c3148f5cb02fac8869b5402f78a416dad215ed76a237d7d04bfdcf5bbd625dd3f84602d826c30b834344e158acce1b812634951e00fbc40ad826bc9e96}
\pessHexLine{9455864e804410556b76be746bb29de8adf5b3265a88541a392f5263cf0a0a45bef83e0b814554f1e0a61618627d95413b150bde72afd90f2eb3755d8c16da4af4e7abe5afbb833e1339e8f50a6323ad4501a8c302a6012a0e7f3ceaf4d64b6c08c06fc3c24fd9811578fb680804db604171d8181417a331a50ecbd005a50f23d7a1c3cd060617a755c102e0a6240a436d47ff4ef0d3397a2894b0edc2acc37d}
\pessHexLine{7e8fa4df5fad59155d552d9941897b8d15ef1fb08a39ab076cebe0480344a03840392ad487cf98e75cd2b0781e8b6759cab8d94cf46357c5bbd293d717cf9ffde502cbe298b075f1bb9d5ce94f17bfd97d7db95b517b5ba61dbe4c8b834a3493b77c336dae745049ca318544609a0da63346edbd56f5d677c6bab4478ba25b5a259b893e938e2ccf8d0ebb6bfce4d9b10da2deac0a239a61a61ef17a780bc7d5}
\pessHexLine{7be99a08f3ce396bb282806c89edcee2e46023aca71379723164d8d4e017aff8b7127d7e95fd6e5d978d42c17aca064e138601d64752e9308dd1dc6eb284d4d98aa6ae6d76ca6ef6ae961c310b8381ba2e8b9bd0fa6b074b314cc2234e503028cc92b8bd1b0cf828966f0a4da50a9f26134ecdd53c2c007dc0677db6195aafac1340625202969b218bb306e4acd54f584d810b36d3eab3676b156eddb1a82450}
\pessHexLine{f35ac95ebdb931d4c9624912b296036efa8a45549c0c58fb6185e7a0b8365ae5147cec966890f129fc99ca30c804181083d3f0e514b602293a4ca79d02e569b1f040294caa015e5abac0114dcb430e5809a0e621b8e848f3508e807f18ba581aca6a0c0b2034b02158ec1c16b3561a60732d19df980c1c9a51c3420246a48c6f773dce392c3634fafc25d474b91250477826f281f2c476ebf0d29102901e56d4}
\pessHexLine{b49271168fd75a2bd8788c05415e94f14fc2bb03e9092dd9f7ed449fc958dda5f4acc94a280948a903ca02eac1a57bb0275825ecbb48d64ec3e05d0793f2567e866348ae69b21e24395af6d26256c256a2cfa4a3e77bb9bda4c39fe6bcd615aa0ab010c3b96ccd44e7a8f056314eab9746bd5886b1998e36938044e44122d896dec3b01fabee2e1725de4ef499547577c276f1ecf2cd2b1a6b94a50146b61f0b}
\pessHexLine{83a903374f6634b2ce348462efb1c29224cada2458d3a75c3dc3a91335220b535bae7ab395e8f32aeb04bf47d6061a48a72b91b747b598640b166ab14b8f4e7866bbdbe8790e4b57a94657cd4b015534c94b687d3bd167d2d68bddf7fb9b7580dd3b673d00ac3b540fde1aace3f1133055cc83b96117252690d240ee5809d531688757b0bbaac08fb2d8ff642bd16752d309ab89e314abb546b01db3460f5eca}
\pessHexLine{dd5909ccdeecb15bb4b4f608d0d09d378ed680a432507728526b5aba58da4ef499d4f4f2355d5eae668019c86f965198ac954d0665b542ea51c13d2805b6925da354eba705223b684e1899094f350136ab2e02f4ed449f55532b994c4f008fdd5aae568f5788d651205b8ca3a58d053056cd3a5af32914606870b4299ef0c90a874543162b9d6c26faac8a5a8b120658c6b110260cae3a30fe0e3207cec57615}
\pessHexLine{d42718a1a5964d9a8417054ea439acc76648a35be2e11243de4ef43935b522dacdc3807829ae585ab402e854ebf782998fc632420796b6b69a784dcb932140e62c816b03e3f0cb99b0db89de5a45ffed9b9717bfd91f0efb1f547e7fc587951c66126b2cc9c21a2355eb61977ab7b099e85baad3c76c1c2364ac860957ef7af2302220ad55c8a2b5174bde6e25fa2cba3aece43b5dcd63e0a6adde5273dd27af}
\pessHexLine{9d55aca062b0509991c0f66bead6de5db2b4981a5061510b61cf202030bc8bc54cb7137d463dbd38ecbf3bd08a3a1f140387e8cbb1e609bb50adcc9d1b2d502ad677afeb4820fa01b87038051ab4f654022b0354e8a82c050a6e27fa8c8a3a01471dd35e553ab81756bf2fbe08e7e242b138e2c9621d392b9e1b1b074b4285b0020a5887c0b00024a5c598caad449f43555fd1e1f0d3bdc256a0f23ae66c93e1}
\pessHexLine{b081f42ab5ec46b472c775366bb53dc1fa734d3e0bb04f6d3ab4252c05a022eca69f1d45fe332adf4cf4f9d4744248851d90914cebdb903df647a260b36be0d918187c5676cad1f9e9f01b0ddebb63efce98a2f59c59da7bdb893e9fa64ed87ad53267ad493b73c2335ae05fd7e395be680e755897525b19112b8135b7602ddc1923c0e266ce4b6e0f2687ad65ae176b8da6d64cb4589365d72bc080463f18ae}
\pessHexLine{afa9e792291984b07244aed566059b7c3cdb09e77b45bdbcd115e4a5792d56d632452bac8457296c37d570d6537314db1504ab9be4189ddd6767ca7e5ab8611896a7bf741ed59365c959c029f138f6b08c5000401359c432289d58064a8366b201750b6564ebe50837885df92574f4d7fde11f6bc101e3a5634d7877c57688a1f929b580b052a301960fa013c1d208efd2a1482ad5b2903deb081e8068315f67}
\pessHexLine{33d167db776b8e9f28b3c762374e614d7267b15a78846d00c70323dbbb853f000476bb45e8585656c8bd5b01d80792bdb7137d16fd9c709b30d2b48ee3da08e6420269a8212433b539e2cdba5889b85aa426bc9d6be4b2f5668cf3d88bbbf5a5f09ced449f4749c73637972aff4c604eb1e92148f0cd7718973460abc0c0784e58a200805d8a7505a85648991bc0e350009e8a75301c5321ec94a543ceed447f}
\pessHexLine{6905ae6080d18752e6e4126166bae54cc6dc2d20a97b2c806e7d4b6085ba4b1c40e6e0f8530fd68182ac1a545dcc0ddb4cf499d576d2ad5f96181c1d43b4bad5aca920b94147732eeb04a5b5fcd2988e1dac5bd45cf1dfd1b31d2b818c2c5e8e32cfe2a5b9a04098114854128cfdb0b0f900c4597cb09b1947a040343973c4ff12f6f15457251639ab5bfcb7dde1e6a77b9dad005889e0b1b3f5b319132ca4b9}
\pessHexLine{0c6535021c84c65a71de09f0348063979653ee5c7d8bd1c741112b66892f6f27fa1cabeaddce3b01b7d7080c9a0bfc3b4ccc84dfa6de8dd3023ebb985cad4363b1fa59a026de59ab5ecbb96f56a8ee581b69b120c156a2cfa1acffbedf5d9da0a71cdd1cb3682d9657016a5bacf537ec45f1d6ec10bbce5b133b78343bcaec4dac44412e0a0005f0ad8bb5a836137d0e3dfde94a8fdbef18aab8024a884f43bb}
\pessHexLine{d545ad11fba20246ab559d8f318da8a3c46eb5e75b9a253a963ef304ad1b13e6cbde71b13fde66a2cfaaa795d70e12ec2eae89855be6768c6111eb3ca5347ab45ad6e2adbf4911505c812f0f55dc7453a238d8fc5016eb86b7589a976c6d5d9395a115c0816e7b0ea64a5beb32d8a25a6601099d9ed84f5f1297122318f4796df93b3d9d7287cc60666ca1a8be90c51286866dc2315bb866001564b0b4067f65}
\pessHexLine{0727a382e5666b1569a72bc2612e19a9a0169b50409bebb1687aaba558df49375ab27434d82b2791ba87ad07056d7c4c6d83d6e648e0a6e98be86a4dfeaf8f73f4a199744eb1ba6570d8201ea353c6cb3862ec17c0454b1588d628dafa9e90f3d6933e8ea5db3e557cdeca3175408422a6a50c40eaa8953183d5fbe721d3ee68a8828cfb896f9aa20242dd67617f560d7da37c7b385890fd6ff6b76bda6fe7a6}
\pessHexLine{05939714fb0c6614ab037b6fc41873b02de862c4be0c56da842afc54a8f059dd8ad1c26be1ffe7e2b5e856a2cf619f8e9aba3e46ba9c1014cb7852b14e4c7592459797919a4daad5ecd0d4bb11ffe9d24c60b901e8ba6428405a8f96660104ba580e642bd1e755d74a7b0eb36dadaa142cb646096c4d306a68c59a42cf064c2e95c084bdd590d441921a1d43a70d2139d8e6c5c6465b893eafa64e805356aa17}
\pessHexLine{84ab6bd3006ce867eea91a89d1e05d008eceb5075fe0bf7bae8961eb83f5e149302fd646ac2c9651de4af479b5b5ee24d4476fd584a2338408e417d9fa2faae580a7d6d4959153cc0615b041bc7569d701a4883d52d497c57ec3db893e87a25ebeb95c930ca27182c15b326a4ef0cbb592ab3a320d57395b8de88aa99eae4c00c36001c58c6d43eaf19a158c632e5e646d25fa1cfaf9ebfe20a75872a0e21e73}
\pessHexLine{b1f6d1c902317bb0599ce0f00d20b0295b7f27026ae460c1bf56b4aa50ccd62db6745eac32bc9de8ad15f5edb7ffbef6a0b84982c311578d5888d5f21ad56bc70fbc35d796e0b45b206bb30dd0acb42790e748295136feb178d507163734656b3d133d00a6d73900963a30aa07101fc7a2d51627648d21290f00fd4cc5a556a255d23f1b823aaa670ffcc43757ab92cf808709c6c00a3b486b2dc27658eca95d}
\pessHexLine{4b1e13cf268f69ae5cc0d1462dde0ac19a4bea83e0cc177b236c27fa1c8b682508f091d8d989a38837ce02902ddd0da0e29601cfa9364cb685c3b9d41d5950b4dde662a14dcbae4fbc68adb7127d0efdacbdaeaa0cec26d63365c6a91ef858eb2839448a561eb6c0eb8460153ef0e0bd5a15fb02961c2cf2cbe37597ccf576a2cfa2a03dd3e5b3b5ad79c99a961fabbb56d268f42a6b2bc53a2efb525300d31d}
\pessHexLine{568bcac56255f29cf80e72aa805fc585b1e4f4b7137d0e2dfde97b3dcccbfd0f56ab40562d28b20c0cd027a014003ce2e13dfc4b8bc559103dd896e334ac1e05cc76b0461a0a2c6d7d0a9bc2bb2fdea66f27fa9caa5ad3fe28c528807798f9c470710370c5ca03746a8340132cd127242b5511616b479c3116ea554b87d3ea7df1720ac2b5566d8de7c0ce12ab10425a057f8fd2b98e6cb5c7ad4e7c0064043f}
\pessHexLine{0e1d3b2ef994dae07656cfb67a0da50037d3a4e0994320c0de9a43a699b92507ff0e5a200eb0ae724f20146df690b37239f6e1eb73b144611bea02252b8b8ec1427e589df4dea60f8d992bec91f5a1551f4c41be5aca67033db1ecfbd14a3cb382d65f702a809a6ab1c63c145ac5e3a7aa62c5ba1c534cd94a795be9d3e2226b0e20ec6efad8f01a3d03f52da147cd5864f0fe303f9ec55a0b250b4bacea8e79}
\pessHexLine{e60433ed3c940fa35d7254eb6a361838c0b84aa5795615bdbc1d37075a6bb6612e634abde744b5c49c24605378e0bd60058a35e4e0ec605185192f538b06a945cac486c8d52dada3ed449fc316fde58af7afdfdcdeacb81f48a26235161c5bcbe56e5d127aec2169a8f9d81da0654e4af84db003228b734e5628dfcfa870dc4bc4bf59ee14561b98aa752070305e2dc454ed824e93252860e7f57e6c53ab2249}
\pessHexLine{5b742e4e408164b18774d685f41fd6bae115edd6d472040367aaec0cb980a17bb81b20945a036c76836502d2836e82a5e087043b9d27fe6c2d4b862ac0e1d2adb85a95dd9040c0baf50c55f2c11a4250138e6069d8d200d79cab6fc0e106aee1ce027c5deb4cb3d6b3abe8e50d7db72a7e35b0052b7b4b138eddf93ea459455391c0f8838094f1f45ef09f14158c6d00f0586e2658434871e9bcbb8e619d1d13}
\pessHexLine{906219adf76231151aedc65db9b50c2f7f2c4b9cd8caa7e3f7a1601dd1b14216b1df5c47cf6f2f6f766f2e777c57e6ea19f3edebdb4beb19f3366f98aef65756eaf1a8bc155774d87a858245716790f363b8321ffd73813bc70f30db39d64cde96560bbeb96e718330cf4663178baa6d267a2333b5427987c36e4de72a102dd0f3409dc284d7b6362932878e2c11d080e0993877d8adda689458ab77708b1346}
\pessHexLine{9b63eb352e19aeed447f31adddc562bcb8bd7e25fb1fd6b493cea308208dab1d382acc894d38b863fa6b01501c3064b31e9b39c07db5d89cd5001389da0129475f0a5324bb8dabaa7641179b8f132876cc26911313c14c546052ad694efba20e5ba9f03100f6bd58e86dfbe2fbf56db7b435b1c2de0a66589cfcf478e69143b1c68b62edb141c8227980f7ea7ac93558dc800368ac762dc09eac47ed9299db4c}
\pessHexLine{f4975a74c714ac9536cef5448ec4b88d9f3cad8e8f369781deed8e57c86c5401b3f3de8e6dc18d1c7e18fdc809eb4e17c362b713fdc5147744f96b8f6812a057acd6b7d6923a8db814c60b86e03975375253bbbf746044adba6a47beda85adece1887db90df576a2bf98ea6cb99d72b19541798f098c45ac8c38a63f15ab9294ea6c0eff247848e12cf0818dad302b5018a04977b328e0ebd2c2abb304ab0698}
\pessHexLine{c6a8e0a43ae0488d1445c597446ab0b1dc018146c6b759b640866bc5e72668779416bfb8a15bb9574b0fc71b2576e2e0e562867bb36bbb4c1dce807cb69e23e0db717a3b95701a418c73c6ee0b1ef66ae950793bd15f74c1ada9bf545dd1e1ebccadb692a84d71b6d0986d7f59aa48902cec2c6668887778b924f07f93c94ab32e368d8c55b1f97a0a15341ea043b1ff6a0f46c96bc40f26a8400f238e520188}
\pessHexLine{a9c0f7e27b67eef0b920705baeb33f7ffdedc51ff63fe86177f5dd4949367e2885e83308e4a8c90a40b000a7db554c08a23de76e650fb0f92ab3450663c394a01e0801efec171de756a23758531fea678557d4aea092d6e4b2946971e2ae0863f5e45c5a0124f73dd4111a5081ef3058146432c838e84f48d216dbd16e267a23ad3cc727f435b6195f5ffc6677f38d7e0fc4b5e680c28327ba3aacc1bdf54d1c}
\pessHexLine{c0d9b0df35502ed36106cd4e630d58c55a8b1e071288331790752f96bebfe4fe36137d061dbd7845d7fa35f1cd7e0d308d36c1b1e0b9a69dc301f204abfd00bf67edd8c872f39371ef103a7052b2aa8002e05f191659d2e23d0e803c44046c2e98e594d331df3d831365a8caa903ceaa8caf069d6c354884a57315182be30b62fdc445d767989f0f94b4a63e49b2d22a7838d0972cd93ae9c254abd52a18018f}
\pessHexLine{6d6dc58e1d3314a497da6001e3493e28e061a6b8980689b5d24b0214b29e92ce8327e592e0afa45b67f4e421c031c862eb3d721f5569b668d526609f8bdb5a2ff7a580be864906815edb3329465bde25e74a580999721f701f9837d5013d78988b01269cfd8403c6124a3ce08a38e1179db22e9d916e277aa3ed75afa1df5f1d4dcfa99a2ac1ea045a31b1929d65d6b5222958b50b1aac13b30d760cd09c955c}
\pessHexLine{b672d9d8300930c735ef8b5fac2abd9de8f3686aad8a42078866a35d2e6407a00252ebf188ce8af652e9b3864c922c653490efe06a912b598a6d89987f5a4c13dd4af47954744aae3feb981316c122e1a6b400e600c25fc15f23b02f00ddb1701de5da1b138c94d708e3d2f17a258fc5c2a6db893e8b96d6e40a296c42e85d34f55c228574ac0d62fd9ce3a4638e5d0eb5609a6361188fec8b85f7e2f5e0e516}
\pessHexLine{eb286e277a5bddacdd5cda4a77ccc547cfceaa88626ddbcd6eb7db52c552e79623687b12f86818d36289674d93246b33bad8c3653bd1dbaae6844d35acf53c56341852d782d97541eda6693a81d7edc982c3fab0468fe0ffd80721b55c2b68140c87077a5a3a44df4cf4a6da5911fde4015525ccec82d5388e2285610e39f8d185077bb6e8c9601da0c0bd8b588d510963020195074afd6d277a239dbcfbeb0a}
\pessHexLine{c8539cd14260e1e04403c09e589d4b2a217556b6daa069586864b2d2ee53ad4a748787296639e25c0a51d94ef4466ab93b6abc6fedb7ba5d14bb02dce62236fde484bf812cb644310fb19b220f6c4c769a8ab91e6451b9c95b1fe0e4c13547c873b1880108839b3a04e6756449d3172e83634cde11890bd6f14f2ad88b576c2c80c7e943f6c0d670e8dbe6b57ea0a013b16053b6dbf0ded51be9699418de5618}
\pessHexLine{04325b4e3da6df909974a780bcdac10900fb2d9c07ba8c2d2e76f7d94af4b64be80f4ab2bbfa6ef51a0a9a26d68d158836179ac80d624b6db22608a425c248681add2aa3755002a55886bdab1d9fb9b8b4cb008d015a20c1c9244740c0a5a7eac1d0678644716dd0b03028a8cb593f72ebeb0bfb83ff586dd27aa635b49a48c469513580a82e39e7c368734a1ebe01d8370b0e29cae0eadda27968ce5119b414}
\pessHexLine{e044b0ef9a465ae6a41b89de76f1fc71fff2077ab3ba8f6fb6c3cd8215afb59769070e53dce46899c8d6b109930d9f1cb0458e49927e5a3ebc9b61524d40c04bbe7c33d1db2ae878dab3563f4726684dab028fd1e1753b59a16faaed38d965e6560ac55a935d7a01a801e9a66677af61705dbc119a8986838b6e8d40c3395973915a7d82ad766421f19eac7344ca45a5346c37dbd20404ed0d37b674a6ad7582}
\pessHexLine{77c72a8f35d464eed7284f6f6085b0a7d98e7dd3ac002cc3428c9a9f16b3033b6157fb9567b162308b5dc5b713bdede2799f74b9a6835f73d8f9155cc852d622c383d8fdfb240f27432946861d966c27e4e049de02672be3453c6c474875b183df56a2b756cf6a162139487320cdd83e9c2cf9bb310b9e6f4c8533b126712d07f832a3d28e06a80017b6ea66788f1e96c22ab713bdb576ee0e305657bfe43e41}
\pessHexLine{020150e0ca411bb345625935a592b5586993e21a359705a46046c2934fd1e96302230875b135d676a2cfa3a2d54c9d344f201aa70ed8169cd0d949d47016e7d72a1d2b9e8352c38e7a6f25e2ecdc2a356bb86bc8382c267f6f26fa2c2a5a73510123d93afb4116315c38c492acff0ae694c40a2a79ccb6cb40880e4c4953ca5ced44afc18e0a2f164fdd4cf4b6baf9967697ab6173f3a91fd3db3a5c4d20c73d}
\pessHexLine{87d643cc39c0ab873eba2350c8942955a93d371a781d6be06b297f7929accdaa345a375505b3731984cdbacdf6e287c593169fa285848dae3a231f6b5e166b2252ad3a01d538db797cfb8a9492e0e175551268a1b661fdbb015b6120581b30dba41963d01a538219e09a471f0d3f030cf2d9cae62fc5aa6d26fab14be62f37bbcb8bdfecf797ef8a2afdfdf66a657cbb854c14b5f3db5861346b0611b21bcb0e}
\pessHexLine{2f3331a76302abc0ed7ac21402b4f0b4863adda5d48e666391a66f25fab314f3d5255d1fbba69f542441244a0034adc05cc31a51131e79a8b565c2a6d119420c61580f0af23e77331154a795fda986d896ce0253c3fec3d4636f4ab38208b9367f2ca007aae0ebe400702c39771f52b61e85c53acf5b8697b30c13fdec3d74a796638db2351732a0dcce5b315f0e566f1b2b5cc64cd6bca965776c04132db63f}
\pessHexLine{f530a1119f8a3a52edd67512ce64c9da92a535e2dd6050d9653048ce0e06d5678989b4c502388cc581fd04766581a41d6b49184cddf2b3fd469af87a77f562ffc3fdf9d66fe87a777df1eccd1b5d5379a4dbbd11ac2d8de9a4c033b49acab0236feb2ed9c06b7c9ed3f79c2d9fba63027d07b59e5a1b164b5eba86d94ef467ed9e8f28e705ed56c45617e0d3007b181d5b0eabb50072519395439e93285a773c}
\pessHexLine{2d9dba58040d2cc14cd392a601d114ff5e6cfab599e88d55b3e26e0af4ba024d746b7057320028e83759f5a78617a9b5575fc43238b1e645603b85ed8d30b7b0187db1e4d876a2b7d1cafaf09c10471e94a530306967cce3c43f98aaeab0d6f1260d9e13ce72b8d8aa1d1180f4a554302031475ebcf2dd4cf4164ab1a6b02ff4f0faf66665c76e38970a24052734a3dd30667156ba1766328f0477695520a36f}
\pessHexLine{c50253c3f1ca0046522b10aab722324b4469806ac391c15c0400b661b6d635df2dd966369602cf6cc6a4001fce188ae3e67db0daee39146b90baa5ed5d6168bb062ce2644d0d868f2344528a602c703474ecf4679149d66cd192032cac517858b55083f2653134723bd19fb544fe4837f7a6e4b40ea7ea384fe76da64aecc34a7b5a11c116935aa1712013f019ea16f76fd034f3a096ec4aa60ef28b45c2b613}
\pessHexLine{fdd98af97af7a3ca5f7772f3ea6d17bc0fc26c5728a959366b09567ba2f6916a48c3891d3c5ac6bc00712471090408d0cd4d6b6e54bdf5c598220320b02f36a0dc4af439946405654ed25488926be66371a00883902bf64311b20b69cbbae43e7dc48ef0703614191cd0789eb7a2f37671bd0468605c471337629e25b61c60a09c66cb240b1035c01229251a0c29251aa2694e46f382af5605b0dcc6e0fc4251}
\pessHexLine{c76e6e17ebba6fc16518d812cc6f7542f02b60cbc392a72d1ddef7e4925515aa512d10d40e0cac256ba4888f03e02e1d7b168b84985d80f4e6e8a9d528d076f22d2a306f1b9c87269a4e2d37d1e9b062e35629dfe55e3b90f01975634b68856ef0a2702849e02a62f582a541431b28929d2bc1c38a58bf30e9555ad6d0d43af8916d04f8a11c966864b29b6fe9969f53ad9d88c1969481856b104c46b7a285b9}
\pessHexLine{825d6275b19a6e24f594412941cf52efe7d0cd9afa0356a65a40fa93dd6e1859f4966e0fb401976b37679854096429de5d8c3a365fad903a76532e6d51219b89fe2c93f38d5eefe4567f7bc57b5915a9ce96505b3d30ea98c1e3253a5b024d73308ca181dc91ebae57c365209bf824c07b9c7ec46a97458bbd5bb713fd7195e0dfffdb3e72fce6bf5ded6ff41a1ff85fc75ffeea1b7d63b944f244f4cd411976}
\pessHexLine{569efc01cab8780dcd5deec613de5fdda544d3e59383fe00efae4faee8b55e3fa12b7972f3c3fec391bbd7f61d4f4cebd74fef9feb57cf49f4c9cd2b7da23f5aa2c9eee6c97ffce99b274c57ac9797472cf9e4cd61bf9f4f0efb717b7df3e466ffe44a7fd0c3936b88bbc40bdde5a63c39dc5eea7ba9cf44f085265676562fca1ef47bfdf15f6f0ebbeff6577b2090c38eedf7fb83be7efb6007fdcf5b7c5a9e}
\pessHexLine{8c9feebfe3b5391b7df2fdee7a377697bb9b9fde7dc11ff7ef465f03f21ed3adae9ffca0f40fbd52f9972757fbfbc77eb5c7735d301e7dfffa09fdb8dbbfbebeb83a4628fd4d94777879b2677dfaab7713a13fde80a1631160fccd0793f17e953e7d7f54f8f4f9b3bf3c7d9b97fef42e2be7e9cfdae9be7de2f5c3ef03a8de5d0cbd7f34bcd2f77a6573f3377ea5fc0f5ba0cf2e2f9fbcdd124f5ed1f52b4c3e}
\pessHexLine{fe2c4fe6016f7c37b3841978b3bb82669efc6e6793f11adf6f4abab9fbd40ffbc33fb0d1303daa4fe6eedd4cfe0a34ebdd14db97fd163ff8e9c9ee8a2f6f6d82efe767770d91f8cdddd45df361f7e6e6fa826ef15a4fdffcf45f6df2af6f2f6f9e7c28edfed77fbfc6da99fbc3f141e7ee6e1ddb873121ffefbffc7f504b03041400000008000000210096e10d73880f00008031000009000000766572696679}
\pessHexLine{2e7079bd1bdb72e3b6f5dd5f8130d309b92bd197ac7371a3c9385eefc4d3f5ae623bcd746c95039190c535453200695bb3f177f5bd5fd6730e0012946449bb4debc924222e07e77e03f2e517bbb592bbe334df15f93d2be7d5b4c8bfdef13cef428ceb344b5835152c2b629eb15216c584cd8aa4ce84620f6935656f05cf7bb82467f154c477f8b39062c6f8635acc58224a9127228f53a14280b993ceca4256}
\pessHexLine{8ccbdb924b25ecf794ab69968eede70755e4f677a17626124095bcc225cc0c0fe1d32e910d1c35adab346bbeea31a01c0ba59a9179f3b312b372926642438f8b3caea51479154eeaaa96409f597735958227c3a2c84e1f455c5785ecb1079e563df6e6ece2f22a3a797f3e7c7b7a75fa7a67e7e2fdfb2b3620d4fc2842e051148400abc8ee851f8440321cb0333c7b07abbcc36ff8dedee177878782ef7f2bf6}
\pessHexLine{c67bdf1f7e37f9f66b117fb7b7cfc5fe2b18e1fbdf7cfbbdb773763e7c7f8190a508e3625602605f7affbc512ffc1f8fe09fb21e6769fc4729d37b5e893f66a2e2c18d7a19bcd024c04f58c4b30cc77ef4af6f1ec2d1cbc0eb21b8f360e7edfb93e3b700fca3373cbdbc8461ef979ae7553d3bce6ef10b47872879fcf83955c08114b401bf8e739ecd55aaf0f79b3acb9a65435e0a7921549d5534792132c195}
\pessHexLine{b0eb9c99b3bc12b742fe0c3cced25c3843bf1552552766d7392a1def8e351f3f499e83f611bc5f2e8e4fce4f8049450ebca6a1e30cd517d076869f7676123161aaa8652c7cadd2c1d10e83bf5b59d425f0430f86aaccd2caf7422fb8de1bd182249522067073584422df655e5daa0af464e6b1746220a4f96a963e319129413b099c14a06f790bb5a715e8c5d2f941882617a97a32491f6104589a7b812624ce}
\pessHexLine{0a055aeb576059a26a28e1e51425fba4f18675f7a902681d7af12fb5668d58d3b676aec5b11972709522e3557a2fe0982e335bd8a4840a16683d0e27699e8036fa7ecbc8dd060eda0b4fa24a3c567ed002219cae35e811929482fdb2492119fd00aced31400a0e75e5860b48cf9f1a88eede0ef42ee59a61b85023a3bf0d9b5df9110c230c6da3d2371c4641217fc839850fd3349efa9e919ee17e5e54b4ac3d}
\pessHexLine{5cf214b4e472aee0e8d34724057d2d7b157e7d18eeb154c1b9bfd7c0c08415391b1e5ffd1cb24b016a757afcfafc349c25a1017e2fa44a0b3abf718721f9eaa8a8abb2aefceb8c9cb8d7ef9bb5de085c3a086070256b100868765afa1d54c17328c125d021bd9bb13de2d50d207713eedd8c41e5cd60b08ea2ab29d141bec1d2a3984367c8de14759e308fbd6c00ba4cd7989b19cdfc998e1311c60be59b2f83}
\pessHexLine{058fab1ae2d81a5678b76985f6da3f817f03e10d001893e2be4f518b1c21f0793d9fcc615f4040387bb7860b13ef3759e4b71671200d75acc88fd8470de2a9ab261625743b61c6efc42ec5e95d18da457eec9eeb792f085315818df96b65f01305790b138c6222aa780aa6a15899e639e857cc81476c9282b77d46c78c34ae3760e6f53aa6f54281c18ac45f26a8e4f11dbf05871e84b75931f6bd17bb2be105}
\pessHexLine{c1480bfd4ec85c64911465c6e7bed60a48677a3659e9b10fc558193e506e830bc123c61054c0ef14b962b54a410aa87c27a812427ea5c064d3b2041668c06f205338d36e86921904164febfc0e9d9b711fea3a3d4a5fee1f8cb48341ef02d1e956f87b3dd0d6dc784705fab47f108c1abf6c3027688eb874de3500871b573e11840125ba381dbe3dfe4774fefef5af6f4f2f071ef0ed4391e6667beb3551c7bb}
\pessHexLine{da2eebbcb5f70fa8c8fbf8afbf11ff3457745c01d58e1f920146a9aed496ff00af0121ea58031a4f02463570ce1e9e0d4f37c1825d424a77d7e5d5ebf7bf5eb534811c85bc079900cb31638078312bee4529054545cd4894a4179008700d4a01e1851a291d1b7042f9c14a84c0d408b602475f290cbb5dc823377212646d02719108b4a10649b07e12ca4238252bbca8f32a9d8953290b095e40cbc068029b70}
\pessHexLine{88200951f091203cdde41f1d1aac5370cccf99a5294ad097d35730b7c7e8a190a0e16a3003ad3930d611300e360f2b8f16216790f5f93813ce78e96b0c7b46f58360850946361f59658ad5ac5cb2442c32203103ff6f74bea91ce636b741217286460a698a3e0d01a7e03c6798b75b8b4464514a033c087d8a462934e77716850f1242bbce36bc9bdc9891b551083a38a819bdde144fdebebffcf5e2748021c3}
\pessHexLine{c03676f8593678a2495e3645c7d8d658d26633dc6068ff7323dbcec0361b9711d56280dbd6b450ed305bcb4425ac9eadb6331be29c29137b509c900e6ac5eeb1173d36812c663a7807a5460ff01758f6453a63a441272bec39e9599b356abdc1fc05f90f501b6ee039a109972dcdb434049983c5f8ddfcc7ddd056a24635b1e08754fac58b02766b4b023d7c7b7afc2ec284d23b82e23b2438a2349601e60f2a}
\pessHexLine{ded34706814ea767ba3803584022afc004343f3c3301dafd8643cda34f1d9b6a6d79f9b8ade39cf558502d80e5690e8ec6d6907a6dcb0e0509650c890508a2886b259288d7495a61cd6d0bd6f0b21ecf5245c92e568838df0e69b3d32cca6c69c4e55627ac2a5409fce2c4e22196f8ad4e5959fad2314b338be72cf092dbe2388adda2f95378baa2bcb6d8ac98db80cfef92c7b3cfc66555f58f730be31b7080}
\pessHexLine{0215a3021fc32466ad9fa5616f08c8b18671862e06a314e59a0d5a9d35a78fe486b7422d2eb22c35dafb5f237762810da19a4c415c623582cdba0d38ea849a432e00a03ed7402f0c9021f0e4c2c0d1382dcd2ca2433e6f6a1a4a5b9dbaaae344672d74a73a27a9ad60fb9d86d7a20fd7ad20a7c5067501860802ac4306c0e8c6100c81f6bc4e9b67a1074473d85825576b7a405fb26308fd505b2518b7a0b483}
\pessHexLine{f24400c24d57d744a104a3394647c5679099cdca6a4e1dd342723937909af64d0840ef04246a53ac74a805c373580f1e48a5d41cd2c993e9a89a65a1f5ee142eb1a38194b73cd5c30de654fa45708cea76b40cc29126c0cf015f47d5d676aa68ad53587c4079e9a4b16d47757b6e85d3b6319b4c5b379cdd61adad3f94c9bec423e4825171a73b042d6990e40859ca3447f19ae677a8a6fce0f01ba72db6bbd0}
\pessHexLine{141bcf2b4ca60250eec7240516564e66850200f41dd09090d4e07600a080bca4e5df357c8f74de06bf50d0a610d76d30e4ca2870aa487dd432a2a095d2078001240f989b3d87991571085ae9fb942411e703361858e03c4f8897a9a2beb9dbb270b22fdca6db32cf3049ff8aaac2c76c39006beaf0431f661cd22755c907a61dd41c8633851904c483d1a6ca165378471b318fa72ae2ff50322fa7d1abcad14e}
\pessHexLine{4bea23b27a4dc909203da77bc2c08528f615e8919c7fe52d54021b0f23d7c720378fc5b4c8801aea9d6fc0e04f56099480f629e084501b8455e1c6230ed89eed226a3762bcd0367536397daab2978bec872980a7e6109e1db01fe83719e39219f0644efe8bec35271b06250533564d1f3bc466f5738d8d567c3935136113118cf6d78c6802c37b9ed5e86f68928ef86140abbba00907ea732176d7470da97d24}
\pessHexLine{43c30a16baea2d1bafa9ada030f7aefcae2f07371160af3fdf59441dd0d4bb97a12e37384fe67196c64e43c1ebe26feb3f08de119c86777b06eb9e51b2e8612af2c1c275df32132aaeee900f0dc065ecb4b68252a2937b461325ddbba2bf4580a1ae735688b3d1cb970338b5f2cdbee5858ee727dfceacd75d5a496efabaf1d06b56a21a843c491662a8fdd369c7b52114e138a42e0383dadc6803923c5a9477}
\pessHexLine{6b1a7f61877b1835f696594ba0d17335ab9f763fb686f464729026cfa11e6f12820b9f643594eb6d842677d9c9b82037419debe627ce9d18257b5156dc52c13e6ac7f0dbbfd6b9e449611b3a4d760d996177c4dc9376072f39ea93ec0e1e27f750dfd9e477b4b364dfcb69e6121e234d2feaae4e574179fdeb4e063ba2e8ddc9690996a6ce714f6b83a806b5d8c65a087f9bc3dc6734b25acd70c2081e9f0cbc}
\pessHexLine{15a2ffac68b9b0ba85d4aa45c84bf43e2e12ed32632c86dfcbf920726c976637e58128493438ed664c6a0542d527d8c0d0b9f65d7518e4bf16ca9a13b1fda67f6f0cf097946f9bc41f62492db1cb772f643ac17a535f76d923db8e1b7592bb56b5a2daec349c57549b5d381bdbd46e2e1ce866f5a2a4d6b46a9f111fb6a19fddb449aa6d51abb16e49b3ce6c31236872011de8e925c29ffdd062e5ab0aac4d73}
\pessHexLine{b7a9ebb7157df7f948d8795a82af1b826d24b6f242a14daed64aead344b49d6c6cd4191e5f5eb27fff8b39d16775c0e9b18f36703fb5219cde20e9aa5417de782f5ee7cf4427ab0b20f356179c41f756039f5285493d2b95ffb163a69e8e6dde91e933803888e223db92a646abbe493ec22becd54185badc5dc044b7c9e15464698c90c648d30800ed706f69bde6132c6958b9009f9e96e960a46059eb6517d6}
\pessHexLine{751407163a6a05a76ad9c3305de818fbe93a4a47259f7a2017c81eabc1016a1f1a6fc4559ca603ed6e9aaba21de05214a11f8b22cc54bc28a27675e41d99b6be54025be5f6095c782c6f6b6c0d0e69068a7515cbb444a73888a2a488a328707662d21571b3c5f7fa7d2b237055f3520cf0ed508f4d45560ebca1bebfb7f222ce42e4d1054ba37bee1bbdbf9ace926213c84df4833f6fedf16876f66c9dc68a09}
\pessHexLine{878475f0cade312465011368c90e88598d2f1bb279241e635070acd0e8d594bfb06b05b969de6f7bff983602a33c742ba0f160259ea59e6ef1191cc2708f7d98a8585580b64f854489c2d9098622ec74815fba4dc159f5d3bcacf1898bb1c731be4051de26c49a467abfd3bc5e83e0df31fecdcdd98006977306f562c2b085c4b110c08717e81cb00707f808796fde2a604546abfa638ed6822f1920f5901bb1}
\pessHexLine{74ae5836b20e11030dc09bb6962406953a618c2c845f5208445a55fd181ff16cc92ceaf27f0ea3a0c20784b0819248fed0234688470d650596d4f7d7486dc4a9bdacda0e157beb6565d7bf383e67dfef1e1c6e79deb48dc4db1d683ce32a61b8281c7cb7bfbbbfb7b787452186f72dd1b15dfbbeedda6f2910b30d8d1bd4b482f3ac3c1425238d6ad353c84d58e8fb8d7e7bf5b21d167a1b33dbb0698d151398}
\pessHexLine{10924e2c1313483553c20a75262e345eb069061517b8f319e9e196f8b9f72f9f85610380d1952ca06ad048987e5827349eabbd908964a081e2d3fcaabb71590374a05c4bd171a60a7b8faef31b9bdff5589bdc11ea4d72d77d6665ee15e8919f8ed0ded6b8f5db2c7f0d8e9ff0a464552cb88745050a027cdf07888536835b1f0775e6e54661f392a2d4643752a2ffe056d53e15348b2887653fb07df76a9f36}
\pessHexLine{097ac860c22d9bd550d68dc13917fa7aa57d1fe85b48ee1539bd9930e3d6e9b863ad236b869a3b7a676cf166b6936c39ebbad77fee4cf75ed59d59750bfd1cfcc52b50dd9fc4fe4c4bfcd20309978b5778ad652ed01a536f9f9fb62955d0b677edff2d105ed94bb0d7b6dbeceb573103af140a7b9e3cef7bd4e585d2d1a942ebdc0ac73cf0c6ca32d8f90f504b0102140314000000080000002100926fbbe730}
\pessHexLine{aa00001d2b0200260000000000000000000000a40100000000414c4c4f4341544f525f434f4d504f4e454e54535f564552494649434154494f4e2e6a736f6e504b0102140314000000080000002100c7203c134601000028050000180000000000000000000000a40174aa0000416c6c6f6361746f72436f6d706f6e656e74732e6c65616e504b0102140314000000080000002100b641b8a6d50b00008e2400}
\pessHexLine{001a0000000000000000000000a401f0ab0000416e616c797369732f4361727279446566696369742e6c65616e504b01021403140000000800000021000976d6460b080000e91b00001f0000000000000000000000a401fdb70000416e616c797369732f436f6e6372657465416c6c6f6361746f722e6c65616e504b0102140314000000080000002100937aa85a870200007605000025000000000000000000}
\pessHexLine{0000a40145c00000416e616c797369732f436f6e6372657465416c6c6f6361746f724275646765742e6c65616e504b0102140314000000080000002100f38c54ae840a0000ef230000250000000000000000000000a4010fc30000416e616c797369732f436f6e6372657465416c6c6f6361746f724368617267652e6c65616e504b0102140314000000080000002100f7e207c410060000621500002d000000}
\pessHexLine{0000000000000000a401d6cd0000416e616c797369732f436f6e6372657465416c6c6f6361746f72436f7272656374696f6e526561642e6c65616e504b01021403140000000800000021007e4727a05a050000eb1000002c0000000000000000000000a40131d40000416e616c797369732f436f6e6372657465416c6c6f6361746f72436f756e7465724672616d65732e6c65616e504b010214031400000008}
\pessHexLine{000000210031a1fbbdd2070000241c0000270000000000000000000000a401d5d90000416e616c797369732f436f6e6372657465416c6c6f6361746f72436f756e746572732e6c65616e504b01021403140000000800000021008c0e1262750c00005f2a0000260000000000000000000000a401ece10000416e616c797369732f436f6e6372657465416c6c6f6361746f7244504275696c642e6c65616e504b}
\pessHexLine{0102140314000000080000002100cc89393e6106000077110000280000000000000000000000a401a5ee0000416e616c797369732f436f6e6372657465416c6c6f6361746f724465636f64654c6f672e6c65616e504b0102140314000000080000002100bbe8e815d9070000a6190000240000000000000000000000a4014cf50000416e616c797369732f436f6e6372657465416c6c6f6361746f7244656e73}
\pessHexLine{652e6c65616e504b0102140314000000080000002100cc34484691110000875800002a0000000000000000000000a40167fd0000416e616c797369732f436f6e6372657465416c6c6f6361746f7244656e736546696e6973682e6c65616e504b010214031400000008000000210042f8ef5fec0a000008280000270000000000000000000000a401400f0100416e616c797369732f436f6e6372657465416c6c}
\pessHexLine{6f6361746f72456e64706f696e742e6c65616e504b010214031400000008000000210001debe0c650d000098380000280000000000000000000000a401711a0100416e616c797369732f436f6e6372657465416c6c6f6361746f72457865637574696f6e2e6c65616e504b0102140314000000080000002100b3b2ba157b020000c8040000270000000000000000000000a4011c280100416e616c797369732f}
\pessHexLine{436f6e6372657465416c6c6f6361746f724c69666574696d652e6c65616e504b010214031400000008000000210048af79af950c0000562c0000270000000000000000000000a401dc2a0100416e616c797369732f436f6e6372657465416c6c6f6361746f724d656173757265642e6c65616e504b0102140314000000080000002100c2b2c751a806000044190000300000000000000000000000a401b63701}
\pessHexLine{00416e616c797369732f436f6e6372657465416c6c6f6361746f724d6561737572656443616e6469646174652e6c65616e504b01021403140000000800000021007c6d982d960b0000cf2f00002f0000000000000000000000a401ac3e0100416e616c797369732f436f6e6372657465416c6c6f6361746f724d656173757265645265636f766572792e6c65616e504b010214031400000008000000210065dc}
\pessHexLine{da04a4030000dd070000300000000000000000000000a4018f4a0100416e616c797369732f436f6e6372657465416c6c6f6361746f724d6f64756c617244656e736553686170652e6c65616e504b010214031400000008000000210080436d7bf00500007e1100002b0000000000000000000000a401814e0100416e616c797369732f436f6e6372657465416c6c6f6361746f724d6f64756c61724f75746572}
\pessHexLine{2e6c65616e504b0102140314000000080000002100c9f77ef733070000f61e0000270000000000000000000000a401ba540100416e616c797369732f436f6e6372657465416c6c6f6361746f724f726967696e616c2e6c65616e504b010214031400000008000000210052d407037d070000601900002c0000000000000000000000a401325c0100416e616c797369732f436f6e6372657465416c6c6f636174}
\pessHexLine{6f724f726967696e616c53706163652e6c65616e504b01021403140000000800000021001518bf04e9030000750900002b0000000000000000000000a401f9630100416e616c797369732f436f6e6372657465416c6c6f6361746f725061636b696e67436f7374732e6c65616e504b01021403140000000800000021005b10a1cb4e060000d6100000270000000000000000000000a4012b680100416e616c79}
\pessHexLine{7369732f436f6e6372657465416c6c6f6361746f7250617468436f70792e6c65616e504b0102140314000000080000002100e62930b5ec070000901600002c0000000000000000000000a401be6e0100416e616c797369732f436f6e6372657465416c6c6f6361746f725072696d6172794d656d6f72792e6c65616e504b0102140314000000080000002100e3ca839f070d0000d22c00002600000000000000}
\pessHexLine{00000000a401f4760100416e616c797369732f436f6e6372657465416c6c6f6361746f7252414d536f72742e6c65616e504b010214031400000008000000210004bd483bd608000081220000270000000000000000000000a4013f840100416e616c797369732f436f6e6372657465416c6c6f6361746f72526561636852414d2e6c65616e504b010214031400000008000000210000685c11720700006d1800}
\pessHexLine{00310000000000000000000000a4015a8d0100416e616c797369732f436f6e6372657465416c6c6f6361746f72526561636865645472696553746167696e672e6c65616e504b01021403140000000800000021000b41f1f222040000e60900002d0000000000000000000000a4011b950100416e616c797369732f436f6e6372657465416c6c6f6361746f725265636f72646564426f756e64732e6c65616e50}
\pessHexLine{4b0102140314000000080000002100370a951a00050000f20f00002e0000000000000000000000a40188990100416e616c797369732f436f6e6372657465416c6c6f6361746f725265636f72646564496e74656765722e6c65616e504b010214031400000008000000210084a3e173cc0500008f1200002e0000000000000000000000a401d49e0100416e616c797369732f436f6e6372657465416c6c6f6361}
\pessHexLine{746f725265636f726465644d6f64756c61722e6c65616e504b0102140314000000080000002100108db5a2ab030000e7090000330000000000000000000000a401eca40100416e616c797369732f436f6e6372657465416c6c6f6361746f725265636f726465644d6f64756c617252617465732e6c65616e504b01021403140000000800000021005e46abdbf6070000ee150000270000000000000000000000}
\pessHexLine{a401e8a80100416e616c797369732f436f6e6372657465416c6c6f6361746f7252657461696e65642e6c65616e504b01021403140000000800000021003eb5e84108050000ae0d0000290000000000000000000000a40123b10100416e616c797369732f436f6e6372657465416c6c6f6361746f725375626d697373696f6e2e6c65616e504b0102140314000000080000002100cac134d084130000b9520000}
\pessHexLine{270000000000000000000000a40172b60100416e616c797369732f436f6e6372657465416c6c6f6361746f7254617065536f72742e6c65616e504b01021403140000000800000021007ead4b1b260a0000ed2000002f0000000000000000000000a4013bca0100416e616c797369732f436f6e6372657465416c6c6f6361746f72547261636b6564576f726b73706163652e6c65616e504b0102140314000000}
\pessHexLine{0800000021008c8ae8d24d040000110c0000280000000000000000000000a401aed40100416e616c797369732f436f6e6372657465416c6c6f6361746f725472616e7369656e742e6c65616e504b0102140314000000080000002100ee3db144e5280000d1bd0000230000000000000000000000a40141d90100416e616c797369732f436f6e6372657465416c6c6f6361746f72547269652e6c65616e504b01}
\pessHexLine{02140314000000080000002100d927e35c3607000080150000250000000000000000000000a40167020200416e616c797369732f436f6e6372657465416c6c6f6361746f72556e72616e6b2e6c65616e504b01021403140000000800000021000c12e14d3e060000c0130000250000000000000000000000a401e0090200416e616c797369732f46696e6974654162656c69616e41726974686d657469632e6c}
\pessHexLine{65616e504b0102140314000000080000002100cfa891b525060000811000002a0000000000000000000000a40161100200416e616c797369732f46696e6974654162656c69616e41726974686d6574696357696474682e6c65616e504b0102140314000000080000002100ce0568e466050000700e0000290000000000000000000000a401ce160200416e616c797369732f46696e6974654162656c69616e43}
\pessHexLine{69726375697453616d706c65722e6c65616e504b0102140314000000080000002100869dedb7ee080000ae1a0000280000000000000000000000a4017b1c0200416e616c797369732f46696e6974654162656c69616e436972637569745769647468732e6c65616e504b01021403140000000800000021006c206e7b1c0900009b1a0000270000000000000000000000a401af250200416e616c797369732f46}
\pessHexLine{696e6974654162656c69616e436f656666696369656e74732e6c65616e504b01021403140000000800000021009023d827050900000b1900002b0000000000000000000000a401102f0200416e616c797369732f46696e6974654162656c69616e436f6c6c6973696f6e417474656d70742e6c65616e504b01021403140000000800000021002e5bdde41a080000e31300002d0000000000000000000000a401}
\pessHexLine{5e380200416e616c797369732f46696e6974654162656c69616e436f6c6c6973696f6e4365727469666965642e6c65616e504b01021403140000000800000021007c7f7cfff0050000da0f00002c0000000000000000000000a401c3400200416e616c797369732f46696e6974654162656c69616e436f6c6c6973696f6e436f6e74726f6c732e6c65616e504b01021403140000000800000021006c1e6c9c2a}
\pessHexLine{07000063130000280000000000000000000000a401fd460200416e616c797369732f46696e6974654162656c69616e436f6c6c6973696f6e436f73742e6c65616e504b01021403140000000800000021003aa8cf23c90a0000112600002d0000000000000000000000a4016d4e0200416e616c797369732f46696e6974654162656c69616e436f6c6c6973696f6e4576616c7561746f722e6c65616e504b0102}
\pessHexLine{1403140000000800000021004c66f9e9f5080000f3200000280000000000000000000000a40181590200416e616c797369732f46696e6974654162656c69616e436f6c6c6973696f6e466c61672e6c65616e504b0102140314000000080000002100112c642d5b0400004c0a0000280000000000000000000000a401bc620200416e616c797369732f46696e6974654162656c69616e436f6c6c6973696f6e4b}
\pessHexLine{69636b2e6c65616e504b0102140314000000080000002100420b05812a070000cb1600002b0000000000000000000000a4015d670200416e616c797369732f46696e6974654162656c69616e436f6c6c6973696f6e4c69746572616c2e6c65616e504b0102140314000000080000002100ccda5686b9060000fe0f0000280000000000000000000000a401d06e0200416e616c797369732f46696e6974654162}
\pessHexLine{656c69616e436f6c6c6973696f6e4c6f6f702e6c65616e504b0102140314000000080000002100ecabcb61a7050000a60d00002a0000000000000000000000a401cf750200416e616c797369732f46696e6974654162656c69616e436f6c6c6973696f6e4d61726b65722e6c65616e504b010214031400000008000000210010efa4da41060000dc100000290000000000000000000000a401be7b0200416e61}
\pessHexLine{6c797369732f46696e6974654162656c69616e436f6c6c6973696f6e50686173652e6c65616e504b010214031400000008000000210003129b2396000000d60000002d0000000000000000000000a40146820200416e616c797369732f46696e6974654162656c69616e436f6c6c6973696f6e5072656469636174652e6c65616e504b01021403140000000800000021006e9ceb280e070000341100002a0000}
\pessHexLine{000000000000000000a40127830200416e616c797369732f46696e6974654162656c69616e436f6c6c6973696f6e5072656669782e6c65616e504b01021403140000000800000021000a8fec198d040000de0a0000290000000000000000000000a4017d8a0200416e616c797369732f46696e6974654162656c69616e436f6c6c6973696f6e52616469782e6c65616e504b0102140314000000080000002100}
\pessHexLine{e8d34b7dfb040000fd0a00002c0000000000000000000000a401518f0200416e616c797369732f46696e6974654162656c69616e436f6c6c6973696f6e5363686564756c652e6c65616e504b0102140314000000080000002100b7255fad1a050000a70b00002a0000000000000000000000a40196940200416e616c797369732f46696e6974654162656c69616e436f6c6c6973696f6e5365617263682e6c65}
\pessHexLine{616e504b0102140314000000080000002100eb11b333ff050000e50e00002a0000000000000000000000a401f8990200416e616c797369732f46696e6974654162656c69616e436f6c6c6973696f6e536f6c7665722e6c65616e504b010214031400000008000000210050f2b2e82e060000de0f00002a0000000000000000000000a4013fa00200416e616c797369732f46696e6974654162656c69616e436f}
\pessHexLine{6c6c6973696f6e5769647468732e6c65616e504b0102140314000000080000002100fb926af8c70600001d1400002e0000000000000000000000a401b5a60200416e616c797369732f46696e6974654162656c69616e436f6d70696c6564436f656666696369656e742e6c65616e504b01021403140000000800000021007e16f484bc060000a7130000250000000000000000000000a401c8ad0200416e616c}
\pessHexLine{797369732f46696e6974654162656c69616e436f6d706c65786974792e6c65616e504b0102140314000000080000002100cd2c5491ff0700005a160000270000000000000000000000a401c7b40200416e616c797369732f46696e6974654162656c69616e446967697450726f6772616d2e6c65616e504b0102140314000000080000002100123f1b89d8080000fc1a0000210000000000000000000000a401}
\pessHexLine{0bbd0200416e616c797369732f46696e6974654162656c69616e4578636573732e6c65616e504b0102140314000000080000002100cc4ddb2c87000000b4000000290000000000000000000000a40122c60200416e616c797369732f46696e6974654162656c69616e496d706c656d656e746174696f6e2e6c65616e504b01021403140000000800000021002c7c297510090000e71c00002500000000000000}
\pessHexLine{00000000a401f0c60200416e616c797369732f46696e6974654162656c69616e4c6f61646572436f73742e6c65616e504b01021403140000000800000021006798ab72e8060000c01600002a0000000000000000000000a40143d00200416e616c797369732f46696e6974654162656c69616e4c6f61646572457865637574696f6e2e6c65616e504b0102140314000000080000002100f21bb13b1e0800001b}
\pessHexLine{1b0000280000000000000000000000a40173d70200416e616c797369732f46696e6974654162656c69616e4c6f6164657250726f6772616d2e6c65616e504b01021403140000000800000021009c6392e6fc0600008f160000260000000000000000000000a401d7df0200416e616c797369732f46696e6974654162656c69616e4c6f6164657253746174652e6c65616e504b01021403140000000800000021}
\pessHexLine{00f9155f21c306000095140000260000000000000000000000a40117e70200416e616c797369732f46696e6974654162656c69616e4c6f6164657257696474682e6c65616e504b0102140314000000080000002100128d246e8c0a0000082000002a0000000000000000000000a4011eee0200416e616c797369732f46696e6974654162656c69616e4d6561737572656453616d706c65722e6c65616e504b01}
\pessHexLine{0214031400000008000000210094ca64b22c0a0000871e0000260000000000000000000000a401f2f80200416e616c797369732f46696e6974654162656c69616e4d6561737572656d656e742e6c65616e504b010214031400000008000000210060b912e6880a00001f250000270000000000000000000000a40162030300416e616c797369732f46696e6974654162656c69616e4e6174697665416e676c65}
\pessHexLine{732e6c65616e504b01021403140000000800000021001aae453491040000ac0b00002c0000000000000000000000a4012f0e0300416e616c797369732f46696e6974654162656c69616e4e61746976654d6561737572656d656e742e6c65616e504b010214031400000008000000210055c3f97ece0800001d1a0000280000000000000000000000a4010a130300416e616c797369732f46696e697465416265}
\pessHexLine{6c69616e4e756d65726963536f757263652e6c65616e504b0102140314000000080000002100a33b9ddded02000041070000250000000000000000000000a4011e1c0300416e616c797369732f46696e6974654162656c69616e506f6c796e6f6d69616c2e6c65616e504b01021403140000000800000021005f34dc3603070000e4130000260000000000000000000000a4014e1f0300416e616c797369732f}
\pessHexLine{46696e6974654162656c69616e52616469784e61746976652e6c65616e504b0102140314000000080000002100a68d31cd26070000e5130000280000000000000000000000a40195260300416e616c797369732f46696e6974654162656c69616e526164697850726f6772616d732e6c65616e504b0102140314000000080000002100293e35949b08000090170000280000000000000000000000a401012e03}
\pessHexLine{00416e616c797369732f46696e6974654162656c69616e52616469785472616e736665722e6c65616e504b0102140314000000080000002100d992885e6d070000371400002c0000000000000000000000a401e2360300416e616c797369732f46696e6974654162656c69616e52616e6b65644d6561737572656d656e742e6c65616e504b010214031400000008000000210057ed4664b80800007019000027}
\pessHexLine{0000000000000000000000a401993e0300416e616c797369732f46696e6974654162656c69616e52616e6b6564536f757263652e6c65616e504b01021403140000000800000021009413df0009060000c90f0000220000000000000000000000a40196470300416e616c797369732f46696e6974654162656c69616e526561646f75742e6c65616e504b0102140314000000080000002100d2c2c0004a080000}
\pessHexLine{27180000270000000000000000000000a401df4d0300416e616c797369732f46696e6974654162656c69616e5265736f7572636553697a652e6c65616e504b0102140314000000080000002100a5c56fed730e00004b340000220000000000000000000000a4016e560300416e616c797369732f46696e6974654162656c69616e53616d706c65722e6c65616e504b0102140314000000080000002100916bbf}
\pessHexLine{352b06000068130000260000000000000000000000a40121650300416e616c797369732f46696e6974654162656c69616e536f7572636547617465732e6c65616e504b0102140314000000080000002100295c879a59070000da130000250000000000000000000000a401906b0300416e616c797369732f46696e6974654162656c69616e5375626d697373696f6e2e6c65616e504b01021403140000000800}
\pessHexLine{00002100f888c50f61080000bc150000220000000000000000000000a4012c730300416e616c797369732f46696e6974654162656c69616e556e69666f726d2e6c65616e504b0102140314000000080000002100b1f4737b42040000bb0d00002b0000000000000000000000a401cd7b0300416e616c797369732f46696e6974654162656c69616e556e69666f726d457865637574696f6e2e6c65616e504b01}
\pessHexLine{0214031400000008000000210053ba713e49080000b5160000270000000000000000000000a40158800300416e616c797369732f46696e6974654162656c69616e556e69666f726d47617465732e6c65616e504b01021403140000000800000021003b8bf26973030000400a0000250000000000000000000000a401e6880300416e616c797369732f46696e6974654162656c69616e576f7264416374696f6e}
\pessHexLine{2e6c65616e504b0102140314000000080000002100ee8f54b6c10f000025310000230000000000000000000000a4019c8c0300416e616c797369732f496e7465676572486561646c696e654275646765742e6c65616e504b0102140314000000080000002100810618a64f0d0000c3240000210000000000000000000000a4019e9c0300416e616c797369732f496e7465676572486561646c696e65436f7265}
\pessHexLine{2e6c65616e504b0102140314000000080000002100be0ff2822b1000000d330000260000000000000000000000a4012caa0300416e616c797369732f496e7465676572486561646c696e655374727563747572652e6c65616e504b0102140314000000080000002100bf86c92ab6040000e50b0000260000000000000000000000a4019bba0300416e616c797369732f496e7465676572486561646c696e6554}
\pessHexLine{68726573686f6c642e6c65616e504b010214031400000008000000210043c9261222060000ad0f0000180000000000000000000000a40195bf0300416e616c797369732f496e74656765724b65792e6c65616e504b01021403140000000800000021000b25ad6a900900004e1a0000190000000000000000000000a401edc50300416e616c797369732f496e74656765724c6966742e6c65616e504b01021403}
\pessHexLine{14000000080000002100306e390e5b040000e80b0000200000000000000000000000a401b4cf0300416e616c797369732f496e74656765725065726d75746174696f6e2e6c65616e504b01021403140000000800000021004ca915c0c20400000d0c00001f0000000000000000000000a4014dd40300416e616c797369732f496e7465676572526164697573576f726b2e6c65616e504b010214031400000008}
\pessHexLine{0000002100aa314b9d850600007c140000220000000000000000000000a4014cd90300416e616c797369732f496e7465676572536d616c6c4c696674576f726b2e6c65616e504b01021403140000000800000021001c3551a0a80b00003a2000001e0000000000000000000000a40111e00300416e616c797369732f496e7465676572536d616c6c506c616e2e6c65616e504b01021403140000000800000021}
\pessHexLine{002c2289d8d006000079130000240000000000000000000000a401f5eb0300416e616c797369732f496e7465676572536d616c6c53656c656374696f6e732e6c65616e504b010214031400000008000000210083c8c6e683060000d11200001e0000000000000000000000a40107f30300416e616c797369732f496e74656765725374727563747572652e6c65616e504b01021403140000000800000021008d}
\pessHexLine{f084a1e207000056180000220000000000000000000000a401c6f90300416e616c797369732f496e746567657256697369626c6546616d696c792e6c65616e504b0102140314000000080000002100a2878621d90300004f090000220000000000000000000000a401e8010400416e616c797369732f496e746567657256697369626c655769647468732e6c65616e504b010214031400000008000000210090}
\pessHexLine{501d8fff0a000069230000250000000000000000000000a40101060400416e616c797369732f515241434d436f6e6372657465416464726573734b65792e6c65616e504b0102140314000000080000002100a11f65e4aa090000f71d0000260000000000000000000000a40143110400416e616c797369732f515241434d436f6e637265746541646472657373576f72642e6c65616e504b0102140314000000}
\pessHexLine{08000000210098badcb45c040000220f0000280000000000000000000000a401311b0400416e616c797369732f515241434d436f6e6372657465436170747572654275646765742e6c65616e504b0102140314000000080000002100c28cb4fb20050000590c0000280000000000000000000000a401d31f0400416e616c797369732f515241434d436f6e63726574654361707475726564576f7264732e6c65}
\pessHexLine{616e504b01021403140000000800000021002b19d864b4080000d51a0000290000000000000000000000a40139250400416e616c797369732f515241434d436f6e6372657465436f7272656374696f6e426974732e6c65616e504b0102140314000000080000002100b9fc25e97d07000027160000280000000000000000000000a401342e0400416e616c797369732f515241434d436f6e6372657465436f72}
\pessHexLine{72656374696f6e4b65792e6c65616e504b010214031400000008000000210042ffebf1860c0000ad2700002b0000000000000000000000a401f7350400416e616c797369732f515241434d436f6e6372657465436f7272656374696f6e5265616465722e6c65616e504b01021403140000000800000021005bc8b2dc940700004c1500002a0000000000000000000000a401c6420400416e616c797369732f51}
\pessHexLine{5241434d436f6e6372657465436f7272656374696f6e53746172742e6c65616e504b0102140314000000080000002100090e3472ed0e0000fe2e0000260000000000000000000000a401a24a0400416e616c797369732f515241434d436f6e637265746544697265637450686173652e6c65616e504b0102140314000000080000002100212f2f86750500002a0d0000270000000000000000000000a401d359}
\pessHexLine{0400416e616c797369732f515241434d436f6e63726574654469726563745072656669782e6c65616e504b0102140314000000080000002100d0184fb52d0d0000022900001f0000000000000000000000a4018d5f0400416e616c797369732f515241434d436f6e6372657465447261772e6c65616e504b0102140314000000080000002100756c3aed66080000a31c0000260000000000000000000000a401}
\pessHexLine{f76c0400416e616c797369732f515241434d436f6e637265746544726177486973746f72792e6c65616e504b01021403140000000800000021006f36d62530090000be1c0000250000000000000000000000a401a1750400416e616c797369732f515241434d436f6e6372657465457861637453657475702e6c65616e504b0102140314000000080000002100685db3cfb0130000243e000024000000000000}
\pessHexLine{0000000000a401147f0400416e616c797369732f515241434d436f6e63726574654c697665436f756e742e6c65616e504b010214031400000008000000210098a05848ad0400004f0d0000230000000000000000000000a40106930400416e616c797369732f515241434d436f6e63726574654d61736b5061636b2e6c65616e504b0102140314000000080000002100d04a6146460700002216000029000000}
\pessHexLine{0000000000000000a401f4970400416e616c797369732f515241434d436f6e63726574654f726465726564436170747572652e6c65616e504b01021403140000000800000021009aea390f60050000fd100000200000000000000000000000a401819f0400416e616c797369732f515241434d436f6e637265746550616972732e6c65616e504b0102140314000000080000002100fadf2555a90b0000292a00}
\pessHexLine{00270000000000000000000000a4011fa50400416e616c797369732f515241434d436f6e6372657465506172746e657250686173652e6c65616e504b0102140314000000080000002100a95d23b83d0a0000821e0000260000000000000000000000a4010db10400416e616c797369732f515241434d436f6e6372657465506172746e6572507265702e6c65616e504b0102140314000000080000002100f18f}
\pessHexLine{77212a0f000094360000260000000000000000000000a4018ebb0400416e616c797369732f515241434d436f6e6372657465506172746e6572576f72642e6c65616e504b01021403140000000800000021003994274e7814000091500000220000000000000000000000a401fcca0400416e616c797369732f515241434d436f6e63726574655061796c6f61642e6c65616e504b010214031400000008000000}
\pessHexLine{21001d7f378a17060000fa150000240000000000000000000000a401b4df0400416e616c797369732f515241434d436f6e63726574655068617365576f726b2e6c65616e504b010214031400000008000000210047db7c05c309000019270000270000000000000000000000a4010de60400416e616c797369732f515241434d436f6e6372657465506879736963616c447261772e6c65616e504b0102140314}
\pessHexLine{000000080000002100d6bc08ce34140000b6480000240000000000000000000000a40115f00400416e616c797369732f515241434d436f6e63726574655069766f74526f77732e6c65616e504b0102140314000000080000002100a3985456dc080000c4170000240000000000000000000000a4018b040500416e616c797369732f515241434d436f6e63726574655069766f74576f72642e6c65616e504b01}
\pessHexLine{021403140000000800000021008c837a378e050000be0d0000290000000000000000000000a401a90d0500416e616c797369732f515241434d436f6e6372657465506f6c796e6f6d69616c447261772e6c65616e504b0102140314000000080000002100fe4eb76cc90800003f1d0000210000000000000000000000a4017e130500416e616c797369732f515241434d436f6e63726574655261646975732e6c}
\pessHexLine{65616e504b0102140314000000080000002100eae58d68d508000042190000220000000000000000000000a401861c0500416e616c797369732f515241434d436f6e63726574655261774d61736b2e6c65616e504b0102140314000000080000002100c27938764d110000c93f0000250000000000000000000000a4019b250500416e616c797369732f515241434d436f6e6372657465526561646572576f72}
\pessHexLine{642e6c65616e504b01021403140000000800000021006828d4b2e60b0000632a0000260000000000000000000000a4012b370500416e616c797369732f515241434d436f6e63726574655265636f6e7374727563742e6c65616e504b010214031400000008000000210051a710eab3050000c50f0000250000000000000000000000a40155430500416e616c797369732f515241434d436f6e63726574655265}
\pessHexLine{636f7264576f726b2e6c65616e504b010214031400000008000000210099c2129fd30900008e220000260000000000000000000000a4014b490500416e616c797369732f515241434d436f6e6372657465526573746f7265576f72642e6c65616e504b0102140314000000080000002100724f29004106000006110000250000000000000000000000a40162530500416e616c797369732f515241434d436f6e}
\pessHexLine{6372657465536561726368436170732e6c65616e504b01021403140000000800000021002d113d5fc108000061200000250000000000000000000000a401e6590500416e616c797369732f515241434d436f6e6372657465536561726368576f726b2e6c65616e504b01021403140000000800000021008d4351a4b7140000354b0000280000000000000000000000a401ea620500416e616c797369732f5152}
\pessHexLine{41434d436f6e63726574655365636f6e64617279526f77732e6c65616e504b0102140314000000080000002100098b99d3490d0000cc2b0000290000000000000000000000a401e7770500416e616c797369732f515241434d436f6e63726574655365636f6e6461727953657475702e6c65616e504b01021403140000000800000021001a6c9bfa72080000391500001f0000000000000000000000a4017785}
\pessHexLine{0500416e616c797369732f515241434d436f6e6372657465536565642e6c65616e504b01021403140000000800000021004ab0be4dac090000e71a0000250000000000000000000000a401268e0500416e616c797369732f515241434d436f6e637265746553686f727450686173652e6c65616e504b01021403140000000800000021005b96ec7bbe070000f5130000260000000000000000000000a4011598}
\pessHexLine{0500416e616c797369732f515241434d436f6e6372657465537572706c7573447261772e6c65616e504b010214031400000008000000210019e988ebf90a000042210000200000000000000000000000a40117a00500416e616c797369732f515241434d436f6e63726574655461626c652e6c65616e504b01021403140000000800000021004a511670bd0d0000362c0000240000000000000000000000a401}
\pessHexLine{4eab0500416e616c797369732f515241434d436f6e63726574655461626c65576f726b2e6c65616e504b01021403140000000800000021004b8959598f07000046170000270000000000000000000000a4014db90500416e616c797369732f515241434d436f6e6372657465547269616c486973746f72792e6c65616e504b0102140314000000080000002100644ecbf2240a00004c27000027000000000000}
\pessHexLine{0000000000a40121c10500416e616c797369732f515241434d436f6e637265746556616c6964617465576f72642e6c65616e504b01021403140000000800000021002f77bc60e70600008d160000240000000000000000000000a4018acb0500416e616c797369732f515241434d436f6e63726574655769647468576f726b2e6c65616e504b0102140314000000080000002100d8c4eacf1d0800006f140000}
\pessHexLine{1f0000000000000000000000a401b3d20500416e616c797369732f515241434d447261774272616e636865732e6c65616e504b010214031400000008000000210089932eae4a0a0000121c00001e0000000000000000000000a4010ddb0500416e616c797369732f515241434d447261774361736554776f2e6c65616e504b0102140314000000080000002100affce8757d0f0000a83100001d000000000000}
\pessHexLine{0000000000a40193e50500416e616c797369732f515241434d447261774469726563742e6c65616e504b0102140314000000080000002100ceccb0c1200e00008d2c0000200000000000000000000000a4014bf50500416e616c797369732f515241434d447261774f63637570616e63792e6c65616e504b010214031400000008000000210068cf462c9b0e0000ff3000001e0000000000000000000000a401}
\pessHexLine{a9030600416e616c797369732f515241434d44726177506172746e65722e6c65616e504b0102140314000000080000002100825eb09c260e0000372d00001c0000000000000000000000a40180120600416e616c797369732f515241434d4472617753686f72742e6c65616e504b0102140314000000080000002100c2ff366390040000ac0b0000240000000000000000000000a401e0200600416e616c7973}
\pessHexLine{69732f515241434d45726173757265526566696e656d656e742e6c65616e504b0102140314000000080000002100992a8384dc040000b90e0000220000000000000000000000a401b2250600416e616c797369732f515241434d457865637574696f6e4275646765742e6c65616e504b01021403140000000800000021008c0810160f080000511900001e0000000000000000000000a401ce2a0600416e616c}
\pessHexLine{797369732f515241434d46617241646170746976652e6c65616e504b0102140314000000080000002100cf97b379b3060000291600001c0000000000000000000000a40119330600416e616c797369732f515241434d4661724275646765742e6c65616e504b01021403140000000800000021004492792795070000a81600001c0000000000000000000000a401063a0600416e616c797369732f515241434d}
\pessHexLine{4661724375746f66662e6c65616e504b0102140314000000080000002100c32efe264f0e000076320000210000000000000000000000a401d5410600416e616c797369732f515241434d466172486973746f7279576f726b2e6c65616e504b01021403140000000800000021006dfcc1d7f80a00008b2400001a0000000000000000000000a40163500600416e616c797369732f515241434d4661724c697374}
\pessHexLine{2e6c65616e504b0102140314000000080000002100908381ddb10e00008e380000220000000000000000000000a401935b0600416e616c797369732f515241434d4661724d65746164617461576f726b2e6c65616e504b010214031400000008000000210088e46637a80c00006b2b00001b0000000000000000000000a401846a0600416e616c797369732f515241434d4661724d657465722e6c65616e504b}
\pessHexLine{010214031400000008000000210011dc0673e5060000281200001e0000000000000000000000a40165770600416e616c797369732f515241434d4661724f726967696e616c2e6c65616e504b0102140314000000080000002100e2b28fe0700400001c0a0000230000000000000000000000a401867e0600416e616c797369732f515241434d4661724f726967696e616c436865636b2e6c65616e504b010214}
\pessHexLine{0314000000080000002100e0eeae91a4040000270b0000220000000000000000000000a40137830600416e616c797369732f515241434d4661724f726967696e616c4c6966742e6c65616e504b0102140314000000080000002100d5f74dd7330500004d0e0000230000000000000000000000a4011b880600416e616c797369732f515241434d4661724f726967696e616c53657475702e6c65616e504b0102}
\pessHexLine{14031400000008000000210021878ae3bf030000260800001e0000000000000000000000a4018f8d0600416e616c797369732f515241434d466172506879736963616c2e6c65616e504b0102140314000000080000002100540ee782a90900002a200000220000000000000000000000a4018a910600416e616c797369732f515241434d466172506879736963616c576f726b2e6c65616e504b010214031400}
\pessHexLine{00000800000021009f1516f4760600005a180000200000000000000000000000a401739b0600416e616c797369732f515241434d466172506f6c796e6f6d69616c2e6c65616e504b010214031400000008000000210012acf5367b0b0000b9200000190000000000000000000000a40127a20600416e616c797369732f515241434d46617252756e2e6c65616e504b0102140314000000080000002100160526}
\pessHexLine{80660a000021200000220000000000000000000000a401d9ad0600416e616c797369732f515241434d4661725363686564756c65576f726b2e6c65616e504b01021403140000000800000021009a0c313a4507000014150000200000000000000000000000a4017fb80600416e616c797369732f515241434d466172536561726368576f726b2e6c65616e504b010214031400000008000000210020258ca8bf}
\pessHexLine{040000010c00001f0000000000000000000000a40102c00600416e616c797369732f515241434d46617253686f7274576f726b2e6c65616e504b010214031400000008000000210039f2721c4b0d0000cb2b00001f0000000000000000000000a401fec40600416e616c797369732f515241434d4661725370616365576f726b2e6c65616e504b01021403140000000800000021009e26da85d7060000361100}
\pessHexLine{001f0000000000000000000000a40186d20600416e616c797369732f515241434d466172547269616c576f726b2e6c65616e504b0102140314000000080000002100a5b3b8608a040000520a00001f0000000000000000000000a4019ad90600416e616c797369732f515241434d46696e6974655072656669782e6c65616e504b01021403140000000800000021002c9d31a4e9010000700300001d00000000}
\pessHexLine{00000000000000a40161de0600416e616c797369732f515241434d46696e6974655363616e2e6c65616e504b0102140314000000080000002100c439d6a7270e0000673100001c0000000000000000000000a40185e00600416e616c797369732f515241434d476f6f64436c6173732e6c65616e504b0102140314000000080000002100abeac286bf06000000130000240000000000000000000000a401e6ee}
\pessHexLine{0600416e616c797369732f515241434d48616c6654657374457865637574696f6e2e6c65616e504b0102140314000000080000002100f568544f71080000021900001f0000000000000000000000a401e7f50600416e616c797369732f515241434d48616c6654657374526174652e6c65616e504b0102140314000000080000002100880da94b30060000131100001c0000000000000000000000a40195fe06}
\pessHexLine{00416e616c797369732f515241434d48616c6654657374732e6c65616e504b0102140314000000080000002100cb8d483fe9030000a1080000220000000000000000000000a401ff040700416e616c797369732f515241434d496e746567657244697370617463682e6c65616e504b0102140314000000080000002100f97f484b36040000fd080000230000000000000000000000a40128090700416e616c79}
\pessHexLine{7369732f515241434d496e7465676572457865637574696f6e2e6c65616e504b0102140314000000080000002100ba523601d7100000f53b0000260000000000000000000000a4019f0d0700416e616c797369732f515241434d496e74656765724f726967696e616c576f726b2e6c65616e504b01021403140000000800000021006b60ab4c53070000bf150000200000000000000000000000a401ba1e0700}
\pessHexLine{416e616c797369732f515241434d4d656173757265644d61736b732e6c65616e504b01021403140000000800000021001e223652d50100002f030000220000000000000000000000a4014b260700416e616c797369732f515241434d4d656173757265645061636b696e672e6c65616e504b01021403140000000800000021009e5c097cbf040000b10c0000240000000000000000000000a40160280700416e}
\pessHexLine{616c797369732f515241434d4d656173757265645265676973746572732e6c65616e504b01021403140000000800000021008da3279d630b0000e2210000240000000000000000000000a401612d0700416e616c797369732f515241434d4d6f64756c6172436f6e74726f6c6c65722e6c65616e504b0102140314000000080000002100fc4291b586030000b70700001f0000000000000000000000a4010639}
\pessHexLine{0700416e616c797369732f515241434d4d6f64756c61724561726c792e6c65616e504b01021403140000000800000021006e57f5d79d0700004a120000230000000000000000000000a401c93c0700416e616c797369732f515241434d4d6f64756c6172457865637574696f6e2e6c65616e504b0102140314000000080000002100a49b564e320a0000711e0000270000000000000000000000a401a7440700}
\pessHexLine{416e616c797369732f515241434d4d6f64756c617246696e64457865637574696f6e2e6c65616e504b01021403140000000800000021004f7b526c10090000fc1a0000270000000000000000000000a4011e4f0700416e616c797369732f515241434d4d6f64756c617250616972457865637574696f6e2e6c65616e504b0102140314000000080000002100133e0a446f070000111600002300000000000000}
\pessHexLine{00000000a40173580700416e616c797369732f515241434d4d6f64756c61725068617365576f726b2e6c65616e504b01021403140000000800000021008fa124fed206000098110000270000000000000000000000a40123600700416e616c797369732f515241434d4d6f64756c6172506879736963616c53657475702e6c65616e504b010214031400000008000000210017d567309c030000010800002000}
\pessHexLine{00000000000000000000a4013a670700416e616c797369732f515241434d4d6f64756c61725072656669782e6c65616e504b0102140314000000080000002100805dd0d6c40a000080210000200000000000000000000000a401146b0700416e616c797369732f515241434d4d6f64756c61725265616465722e6c65616e504b0102140314000000080000002100e4c2e1d63007000060120000260000000000}
\pessHexLine{000000000000a40116760700416e616c797369732f515241434d4d6f64756c61725265616465724c61796f75742e6c65616e504b0102140314000000080000002100f34e8b043d0700004d130000250000000000000000000000a4018a7d0700416e616c797369732f515241434d4d6f64756c617252656164657253706163652e6c65616e504b0102140314000000080000002100dd3773311f050000751200}
\pessHexLine{00250000000000000000000000a4010a850700416e616c797369732f515241434d4d6f64756c6172526561646572576f7264732e6c65616e504b0102140314000000080000002100afab9deea4070000d7150000210000000000000000000000a4016c8a0700416e616c797369732f515241434d4d6f64756c6172526561646f75742e6c65616e504b01021403140000000800000021008ef720ce1d07000000}
\pessHexLine{120000240000000000000000000000a4014f920700416e616c797369732f515241434d4d6f64756c61725265636f7264526174652e6c65616e504b01021403140000000800000021004ae8e27e350800007c1900002a0000000000000000000000a401ae990700416e616c797369732f515241434d4d6f64756c61725265636f76657279456e76656c6f70652e6c65616e504b01021403140000000800000021}
\pessHexLine{00982be16b1108000064180000260000000000000000000000a4012ba20700416e616c797369732f515241434d4d6f64756c61725265636f76657279576f726b2e6c65616e504b0102140314000000080000002100974ca52dbd06000083140000250000000000000000000000a40180aa0700416e616c797369732f515241434d4d6f64756c617252756e5265636f766572792e6c65616e504b010214031400}
\pessHexLine{0000080000002100824459c00e03000092050000230000000000000000000000a40180b10700416e616c797369732f515241434d4d6f64756c61725363616c654c6f6f702e6c65616e504b010214031400000008000000210050c467f8240600009b100000200000000000000000000000a401cfb40700416e616c797369732f515241434d4d6f64756c61725365617263682e6c65616e504b01021403140000}
\pessHexLine{000800000021006ccf494806050000c50b0000240000000000000000000000a40131bb0700416e616c797369732f515241434d4d6f64756c6172536561726368526174652e6c65616e504b0102140314000000080000002100fa212044350a0000f01d0000240000000000000000000000a40179c00700416e616c797369732f515241434d4d6f64756c6172536561726368576f726b2e6c65616e504b010214}
\pessHexLine{0314000000080000002100c31da9647f08000061180000230000000000000000000000a401f0ca0700416e616c797369732f515241434d4d6f64756c61725365747570576f726b2e6c65616e504b0102140314000000080000002100eb94a428f5050000b0100000240000000000000000000000a401b0d30700416e616c797369732f515241434d4d6f64756c617256616c69646174696f6e2e6c65616e504b}
\pessHexLine{0102140314000000080000002100ee55562c030500001e0e0000230000000000000000000000a401e7d90700416e616c797369732f515241434d4d6f64756c61725769746e65737365732e6c65616e504b01021403140000000800000021004d2aa759920600009f0f00001e0000000000000000000000a4012bdf0700416e616c797369732f515241434d4e617469766552616e6b732e6c65616e504b010214}
\pessHexLine{031400000008000000210070e3944cf106000028110000220000000000000000000000a401f9e50700416e616c797369732f515241434d4e61746976655461626c65536565642e6c65616e504b0102140314000000080000002100b5bde9a6f6060000b2150000170000000000000000000000a4012aed0700416e616c797369732f515241434d4e6561722e6c65616e504b0102140314000000080000002100}
\pessHexLine{12a5c518670800004a170000220000000000000000000000a40155f40700416e616c797369732f515241434d4e656172436865636b65644c6966742e6c65616e504b01021403140000000800000021001dc22d259b040000150b0000200000000000000000000000a401fcfc0700416e616c797369732f515241434d4e656172457865637574696f6e2e6c65616e504b0102140314000000080000002100286c}
\pessHexLine{869d85060000321000001f0000000000000000000000a401d5010800416e616c797369732f515241434d4e6561724d61736b4c6966742e6c65616e504b0102140314000000080000002100515665e1ca07000030190000230000000000000000000000a40197080800416e616c797369732f515241434d4e6561724f726967696e616c576f726b2e6c65616e504b0102140314000000080000002100988573bf}
\pessHexLine{82140000284c00001d0000000000000000000000a401a2100800416e616c797369732f515241434d506164646564447261772e6c65616e504b010214031400000008000000210012e9d0c866060000b90f0000280000000000000000000000a4015f250800416e616c797369732f515241434d506879736963616c416d706c696669636174696f6e2e6c65616e504b0102140314000000080000002100fd6afb}
\pessHexLine{a8b0070000d21300001f0000000000000000000000a4010b2c0800416e616c797369732f515241434d506879736963616c42616e6b2e6c65616e504b0102140314000000080000002100ca0c9a6d2b0700005b130000240000000000000000000000a401f8330800416e616c797369732f515241434d506879736963616c4365727469666965642e6c65616e504b0102140314000000080000002100e031ab9f}
\pessHexLine{340800006b1500001f0000000000000000000000a401653b0800416e616c797369732f515241434d506879736963616c436f72652e6c65616e504b0102140314000000080000002100b5ce1d28ba040000370b0000230000000000000000000000a401d6430800416e616c797369732f515241434d506879736963616c436f7665726167652e6c65616e504b010214031400000008000000210082fa36ecfe05}
\pessHexLine{0000e3110000250000000000000000000000a401d1480800416e616c797369732f515241434d506879736963616c446972656374696f6e732e6c65616e504b0102140314000000080000002100148b05b483040000440a0000240000000000000000000000a401124f0800416e616c797369732f515241434d506879736963616c456e64706f696e74732e6c65616e504b010214031400000008000000210047}
\pessHexLine{5cceab9e0600004f110000220000000000000000000000a401d7530800416e616c797369732f515241434d506879736963616c457261737572652e6c65616e504b0102140314000000080000002100fbf47a5946080000a1150000240000000000000000000000a401b55a0800416e616c797369732f515241434d506879736963616c457865637574696f6e2e6c65616e504b01021403140000000800000021}
\pessHexLine{00ba212d110704000067080000210000000000000000000000a4013d630800416e616c797369732f515241434d506879736963616c4669656c64732e6c65616e504b010214031400000008000000210041227b898005000078100000200000000000000000000000a40183670800416e616c797369732f515241434d506879736963616c47756172642e6c65616e504b010214031400000008000000210048ee}
\pessHexLine{c59ca6050000ba0d0000220000000000000000000000a401416d0800416e616c797369732f515241434d506879736963616c486973746f72792e6c65616e504b01021403140000000800000021005ae5999e840700007e140000200000000000000000000000a40127730800416e616c797369732f515241434d506879736963616c496e7075742e6c65616e504b01021403140000000800000021001e2d0471}
\pessHexLine{380600008e100000240000000000000000000000a401e97a0800416e616c797369732f515241434d506879736963616c496e74657276616c732e6c65616e504b010214031400000008000000210095f6ba818d06000043130000270000000000000000000000a40163810800416e616c797369732f515241434d506879736963616c4d61726b65724275646765742e6c65616e504b0102140314000000080000}
\pessHexLine{002100a39fa4e674050000f40c00001f0000000000000000000000a40135880800416e616c797369732f515241434d506879736963616c4d61736b2e6c65616e504b0102140314000000080000002100b4ee83dd67070000c6140000260000000000000000000000a401e68d0800416e616c797369732f515241434d506879736963616c4d6561737572656d656e742e6c65616e504b01021403140000000800}
\pessHexLine{000021006e152349d4050000b90f0000230000000000000000000000a40191950800416e616c797369732f515241434d506879736963616c4f726967696e616c2e6c65616e504b0102140314000000080000002100c66a1958dd050000b80f0000200000000000000000000000a401a69b0800416e616c797369732f515241434d506879736963616c506f7274732e6c65616e504b0102140314000000080000}
\pessHexLine{0021008e16b4a4b606000092100000260000000000000000000000a401c1a10800416e616c797369732f515241434d506879736963616c506f7274734c61796f75742e6c65616e504b0102140314000000080000002100a84ecfdfc1060000e8110000260000000000000000000000a401bba80800416e616c797369732f515241434d506879736963616c5072657061726174696f6e2e6c65616e504b010214}
\pessHexLine{031400000008000000210029bc4427e6040000790c0000220000000000000000000000a401c0af0800416e616c797369732f515241434d506879736963616c50726f6772616d2e6c65616e504b010214031400000008000000210087eb560c69060000870f00002b0000000000000000000000a401e6b40800416e616c797369732f515241434d506879736963616c50726f6772616d457865637574696f6e2e}
\pessHexLine{6c65616e504b010214031400000008000000210003eee7b9c5050000950e0000230000000000000000000000a40198bb0800416e616c797369732f515241434d506879736963616c526561646261636b2e6c65616e504b01021403140000000800000021002396fce18a0600004f100000270000000000000000000000a4019ec10800416e616c797369732f515241434d506879736963616c5265636f766572}
\pessHexLine{79426974732e6c65616e504b010214031400000008000000210084e03f8cc3070000ed140000270000000000000000000000a4016dc80800416e616c797369732f515241434d506879736963616c5265636f76657279526174652e6c65616e504b01021403140000000800000021008fda27a31f07000075110000240000000000000000000000a40175d00800416e616c797369732f515241434d5068797369}
\pessHexLine{63616c5265676973746572732e6c65616e504b010214031400000008000000210063a4f93429050000410b0000200000000000000000000000a401d6d70800416e616c797369732f515241434d506879736963616c52657365742e6c65616e504b01021403140000000800000021003c3630e782060000c9100000240000000000000000000000a4013ddd0800416e616c797369732f515241434d5068797369}
\pessHexLine{63616c526f757465436f73742e6c65616e504b01021403140000000800000021006777666558060000970f0000220000000000000000000000a40101e40800416e616c797369732f515241434d506879736963616c526f7574696e672e6c65616e504b0102140314000000080000002100672c7f9cf2020000240600001e0000000000000000000000a40199ea0800416e616c797369732f515241434d506879}
\pessHexLine{736963616c52756e2e6c65616e504b010214031400000008000000210090eedcf597040000ee0a0000220000000000000000000000a401c7ed0800416e616c797369732f515241434d506879736963616c52756e436f73742e6c65616e504b0102140314000000080000002100594e2db6ba060000ae110000220000000000000000000000a4019ef20800416e616c797369732f515241434d50687973696361}
\pessHexLine{6c53616d706c65722e6c65616e504b0102140314000000080000002100bca9c8b2d8060000dd100000230000000000000000000000a40198f90800416e616c797369732f515241434d506879736963616c5363686564756c652e6c65616e504b0102140314000000080000002100e6c45447cc0600001a100000210000000000000000000000a401b1000900416e616c797369732f515241434d506879736963}
\pessHexLine{616c536563746f722e6c65616e504b01021403140000000800000021000d4622465f0500005b0d0000240000000000000000000000a401bc070900416e616c797369732f515241434d506879736963616c53656c656374696f6e2e6c65616e504b01021403140000000800000021000c16ca821c080000d4180000200000000000000000000000a4015d0d0900416e616c797369732f515241434d5068797369}
\pessHexLine{63616c53657475702e6c65616e504b0102140314000000080000002100042aea4c6407000082120000200000000000000000000000a401b7150900416e616c797369732f515241434d506879736963616c536c6963652e6c65616e504b0102140314000000080000002100068818364907000013130000270000000000000000000000a401591d0900416e616c797369732f515241434d506879736963616c53}
\pessHexLine{7065637472616c426974732e6c65616e504b0102140314000000080000002100529e7834cb070000b8140000270000000000000000000000a401e7240900416e616c797369732f515241434d506879736963616c537065637472616c526174652e6c65616e504b01021403140000000800000021006ae58b9c240800007c160000240000000000000000000000a401f72c0900416e616c797369732f51524143}
\pessHexLine{4d506879736963616c5374616765526174652e6c65616e504b01021403140000000800000021002e74be5a9a060000ff100000200000000000000000000000a4015d350900416e616c797369732f515241434d506879736963616c53746172742e6c65616e504b0102140314000000080000002100ec762b4fdb070000a4160000220000000000000000000000a401353c0900416e616c797369732f51524143}
\pessHexLine{4d506879736963616c537570706f72742e6c65616e504b0102140314000000080000002100eafc5a8b70040000260b0000210000000000000000000000a40150440900416e616c797369732f515241434d506879736963616c5461626c65732e6c65616e504b0102140314000000080000002100f94ce37f25080000271700001f0000000000000000000000a401ff480900416e616c797369732f515241434d}
\pessHexLine{506879736963616c546170652e6c65616e504b0102140314000000080000002100d8a959bb590500006b0c0000220000000000000000000000a40161510900416e616c797369732f515241434d506879736963616c5469636b6574732e6c65616e504b0102140314000000080000002100d673e96a0d04000072090000230000000000000000000000a401fa560900416e616c797369732f515241434d506879}
\pessHexLine{736963616c576f7264426974732e6c65616e504b010214031400000008000000210016a3b5ef3a090000151e0000280000000000000000000000a401485b0900416e616c797369732f515241434d5072657061726564416d706c696669636174696f6e2e6c65616e504b0102140314000000080000002100d1bb0568da060000ca1300002d0000000000000000000000a401c8640900416e616c797369732f51}
\pessHexLine{5241434d5072657061726564416d706c696669636174696f6e4572726f722e6c65616e504b0102140314000000080000002100822db446e3110000774600002a0000000000000000000000a401ed6b0900416e616c797369732f515241434d5072657061726564416e676c6541726974686d657469632e6c65616e504b0102140314000000080000002100326449acfc0a00003e210000270000000000000000}
\pessHexLine{000000a401187e0900416e616c797369732f515241434d5072657061726564416e676c65526561646f75742e6c65616e504b01021403140000000800000021000970bb73f20a0000ce270000220000000000000000000000a40159890900416e616c797369732f515241434d507265706172656441726d576f72642e6c65616e504b0102140314000000080000002100e0714f790d0600008913000021000000}
\pessHexLine{0000000000000000a4018b940900416e616c797369732f515241434d50726570617265644275646765742e6c65616e504b01021403140000000800000021004d69777b950500009b140000270000000000000000000000a401d79a0900416e616c797369732f515241434d50726570617265644361707475726553657475702e6c65616e504b0102140314000000080000002100e6cede379f080000e0180000}
\pessHexLine{250000000000000000000000a401b1a00900416e616c797369732f515241434d5072657061726564436c65616e496e7075742e6c65616e504b0102140314000000080000002100f2b69f9311060000fd110000280000000000000000000000a40193a90900416e616c797369732f515241434d5072657061726564436c65616e5265636f766572792e6c65616e504b0102140314000000080000002100f72573}
\pessHexLine{9168050000040e0000260000000000000000000000a401eaaf0900416e616c797369732f515241434d5072657061726564436c65616e547269616c732e6c65616e504b0102140314000000080000002100d4502a416e0800007e2100002b0000000000000000000000a40196b50900416e616c797369732f515241434d5072657061726564436f656666696369656e74416e676c652e6c65616e504b01021403}
\pessHexLine{140000000800000021008fc10b11780300001e0a00002f0000000000000000000000a4014dbe0900416e616c797369732f515241434d5072657061726564436f656666696369656e74416e676c65436f73742e6c65616e504b010214031400000008000000210019ff45ba59070000331b00002e0000000000000000000000a40112c20900416e616c797369732f515241434d5072657061726564436f656666}
\pessHexLine{696369656e74526f746174696f6e2e6c65616e504b010214031400000008000000210057c94687a2070000c31b00002a0000000000000000000000a401b7c90900416e616c797369732f515241434d5072657061726564436f656666696369656e74576f72642e6c65616e504b010214031400000008000000210090eb581d550b000093270000290000000000000000000000a401a1d10900416e616c797369}
\pessHexLine{732f515241434d5072657061726564436f686572656e74416e676c65732e6c65616e504b0102140314000000080000002100f726d8f6f90700009c160000290000000000000000000000a4013ddd0900416e616c797369732f515241434d5072657061726564436f686572656e744275646765742e6c65616e504b0102140314000000080000002100a3371a5e4a0d0000232900002a00000000000000000000}
\pessHexLine{00a4017de50900416e616c797369732f515241434d5072657061726564436f686572656e74466f75726965722e6c65616e504b01021403140000000800000021008a7c21f02a0b0000f4250000280000000000000000000000a4010ff30900416e616c797369732f515241434d5072657061726564436f686572656e74546f74616c2e6c65616e504b0102140314000000080000002100f40c282dfa08000086}
\pessHexLine{1d0000230000000000000000000000a4017ffe0900416e616c797369732f515241434d50726570617265644465636f646572732e6c65616e504b0102140314000000080000002100a75bf28661090000371a0000260000000000000000000000a401ba070a00416e616c797369732f515241434d5072657061726564456967656e7374617465732e6c65616e504b0102140314000000080000002100b0cd9c3a}
\pessHexLine{f2090000001d0000240000000000000000000000a4015f110a00416e616c797369732f515241434d5072657061726564457865637574696f6e2e6c65616e504b01021403140000000800000021009a9a372484060000d9140000240000000000000000000000a401931b0a00416e616c797369732f515241434d5072657061726564466163746f724d75782e6c65616e504b0102140314000000080000002100}
\pessHexLine{458516e475090000f31c00002f0000000000000000000000a40159220a00416e616c797369732f515241434d5072657061726564466f72776172644e6f726d616c697a6174696f6e2e6c65616e504b0102140314000000080000002100a12af109f2070000e0160000270000000000000000000000a4011b2c0a00416e616c797369732f515241434d5072657061726564466f7277617264536c6963652e6c65}
\pessHexLine{616e504b01021403140000000800000021006b20c33052080000cc1b0000200000000000000000000000a40152340a00416e616c797369732f515241434d5072657061726564496465616c2e6c65616e504b01021403140000000800000021004f2a351299060000b0150000250000000000000000000000a401e23c0a00416e616c797369732f515241434d50726570617265644a6f696e74416e676c652e6c}
\pessHexLine{65616e504b0102140314000000080000002100da0f2b7dff0b0000a4290000260000000000000000000000a401be430a00416e616c797369732f515241434d50726570617265644a6f696e744275646765742e6c65616e504b0102140314000000080000002100e27a0dd68c050000761000002b0000000000000000000000a40101500a00416e616c797369732f515241434d50726570617265644a6f696e74}
\pessHexLine{496e697469616c697a65642e6c65616e504b01021403140000000800000021000db22cf916080000d51a0000280000000000000000000000a401d6550a00416e616c797369732f515241434d50726570617265644a6f696e745265636f766572792e6c65616e504b01021403140000000800000021007b7c7c436a0b00004a280000280000000000000000000000a401325e0a00416e616c797369732f515241}
\pessHexLine{434d50726570617265644d61726b6572416464726573732e6c65616e504b01021403140000000800000021003d462fac57080000541c0000270000000000000000000000a401e2690a00416e616c797369732f515241434d50726570617265644d61726b65724c6f6f6b75702e6c65616e504b010214031400000008000000210082dce709d30600005f160000260000000000000000000000a4017e720a0041}
\pessHexLine{6e616c797369732f515241434d50726570617265644d61726b657250686173652e6c65616e504b01021403140000000800000021007d00bbe6771a0000e8690000250000000000000000000000a40195790a00416e616c797369732f515241434d50726570617265644d61726b6572576f72642e6c65616e504b01021403140000000800000021004b3002bd9b0b000071260000280000000000000000000000}
\pessHexLine{a4014f940a00416e616c797369732f515241434d50726570617265644e6174697665526561646f75742e6c65616e504b01021403140000000800000021009d8e8053d606000055180000260000000000000000000000a40130a00a00416e616c797369732f515241434d50726570617265644e6174697665546f74616c2e6c65616e504b010214031400000008000000210055a45c05880f0000813300002200}
\pessHexLine{00000000000000000000a4014aa70a00416e616c797369732f515241434d50726570617265644e756d657269632e6c65616e504b0102140314000000080000002100514d27cc6f0b0000e6260000280000000000000000000000a40112b70a00416e616c797369732f515241434d5072657061726564506164646564466f75726965722e6c65616e504b010214031400000008000000210019acf39d0d070000}
\pessHexLine{2c1900002f0000000000000000000000a401c7c20a00416e616c797369732f515241434d5072657061726564506164646564466f7572696572556e69746172792e6c65616e504b010214031400000008000000210010c0700ca6060000ad140000250000000000000000000000a40121ca0a00416e616c797369732f515241434d50726570617265645061646465644c6f61642e6c65616e504b010214031400}
\pessHexLine{0000080000002100ec7c95a608050000bd0f0000280000000000000000000000a4010ad10a00416e616c797369732f515241434d507265706172656450616464656453616d706c65722e6c65616e504b0102140314000000080000002100af5e42f1160800004d190000270000000000000000000000a40158d60a00416e616c797369732f515241434d507265706172656450686173654465636f6465722e6c}
\pessHexLine{65616e504b0102140314000000080000002100d992572372060000fc120000240000000000000000000000a401b3de0a00416e616c797369732f515241434d50726570617265645069766f74426974732e6c65616e504b01021403140000000800000021004f04db488c050000930e0000260000000000000000000000a40167e50a00416e616c797369732f515241434d50726570617265645075626c696350}
\pessHexLine{686173652e6c65616e504b0102140314000000080000002100aa8debb9e3070000cc190000230000000000000000000000a40137eb0a00416e616c797369732f515241434d50726570617265645265636f766572792e6c65616e504b0102140314000000080000002100de634823f00c00002d2d0000230000000000000000000000a4015bf30a00416e616c797369732f515241434d5072657061726564526f}
\pessHexLine{746174696f6e2e6c65616e504b0102140314000000080000002100328f64c953080000671e0000280000000000000000000000a4018c000b00416e616c797369732f515241434d5072657061726564526f756e6465645461626c65732e6c65616e504b0102140314000000080000002100308ba2160d040000a90a0000270000000000000000000000a40125090b00416e616c797369732f515241434d507265}
\pessHexLine{7061726564526f756e646564546f74616c2e6c65616e504b01021403140000000800000021000c402ebf2e0c00005e2b0000230000000000000000000000a401770d0b00416e616c797369732f515241434d507265706172656453656c6563746f722e6c65616e504b0102140314000000080000002100a6f1a30d7c0700006e190000210000000000000000000000a401e6190b00416e616c797369732f5152}
\pessHexLine{41434d5072657061726564536f757263652e6c65616e504b01021403140000000800000021009a0e729bf306000036150000210000000000000000000000a401a1210b00416e616c797369732f515241434d50726570617265645461626c65732e6c65616e504b0102140314000000080000002100d7e26faa75020000b00500002a0000000000000000000000a401d3280b00416e616c797369732f51524143}
\pessHexLine{4d50726570617265645461706543617074757265436f73742e6c65616e504b010214031400000008000000210038b0e8ecc9040000a0150000290000000000000000000000a401902b0b00416e616c797369732f515241434d5072657061726564546170656445766f6c7574696f6e2e6c65616e504b0102140314000000080000002100f8a50c665507000077180000230000000000000000000000a401a030}
\pessHexLine{0b00416e616c797369732f515241434d507265706172656454617065644c61772e6c65616e504b0102140314000000080000002100a5a78c76e30b000010290000260000000000000000000000a40136380b00416e616c797369732f515241434d507265706172656454617065644d61726b65722e6c65616e504b0102140314000000080000002100944cc353e40700001f1f00002800000000000000000000}
\pessHexLine{00a4015d440b00416e616c797369732f515241434d507265706172656454617065645265636f766572792e6c65616e504b01021403140000000800000021008046a46435090000bd2000002c0000000000000000000000a401874c0b00416e616c797369732f515241434d507265706172656454617065645265636f766572794d6173732e6c65616e504b01021403140000000800000021005cd3fcaad30800}
\pessHexLine{004f2900002f0000000000000000000000a40106560b00416e616c797369732f515241434d507265706172656454617065645265636f76657279556e69746172792e6c65616e504b01021403140000000800000021003dcbc64105090000de230000260000000000000000000000a401265f0b00416e616c797369732f515241434d507265706172656454617065645365617263682e6c65616e504b01021403}
\pessHexLine{140000000800000021001002ca110c0b00002b270000260000000000000000000000a4016f680b00416e616c797369732f515241434d50726570617265645469636b657450686173652e6c65616e504b01021403140000000800000021004de6f00dfe0b00005c260000240000000000000000000000a401bf730b00416e616c797369732f515241434d5072657061726564547269616c576f72642e6c65616e}
\pessHexLine{504b01021403140000000800000021001f45cfa62f040000230c0000230000000000000000000000a401ff7f0b00416e616c797369732f515241434d5072657061726564547269616c586f722e6c65616e504b01021403140000000800000021001faba164ef060000591200002b0000000000000000000000a4016f840b00416e616c797369732f515241434d5072657061726564556e69666f726d45786563}
\pessHexLine{7574696f6e2e6c65616e504b0102140314000000080000002100651ac9500e090000ab180000200000000000000000000000a401a78b0b00416e616c797369732f515241434d5072657061726564576f7264732e6c65616e504b010214031400000008000000210039271f40e5040000a40c0000200000000000000000000000a401f3940b00416e616c797369732f515241434d52616e6b457865637574696f}
\pessHexLine{6e2e6c65616e504b01021403140000000800000021004da0cac87e050000a80e00001f0000000000000000000000a401169a0b00416e616c797369732f515241434d52616e6b6564547269616c732e6c65616e504b01021403140000000800000021007d9944fb7f0400003b0a0000270000000000000000000000a401d19f0b00416e616c797369732f515241434d5261775365617263684d6561737572656d}
\pessHexLine{656e742e6c65616e504b0102140314000000080000002100eeffc0e1e71a0000e36000001b0000000000000000000000a40195a40b00416e616c797369732f515241434d5265636f766572792e6c65616e504b010214031400000008000000210041a886ee92060000eb140000230000000000000000000000a401b5bf0b00416e616c797369732f515241434d52657065617465645265636f766572792e6c65}
\pessHexLine{616e504b01021403140000000800000021005d463e049c080000ab180000220000000000000000000000a40188c60b00416e616c797369732f515241434d53616d706c65645265636f766572792e6c65616e504b010214031400000008000000210027d2cf770e0600003f0f00001f0000000000000000000000a40164cf0b00416e616c797369732f515241434d536563746f724275646765742e6c65616e50}
\pessHexLine{4b0102140314000000080000002100262149f82f070000fb120000220000000000000000000000a401afd50b00416e616c797369732f515241434d536563746f72457865637574696f6e2e6c65616e504b0102140314000000080000002100c29ba93b97080000d11900001c0000000000000000000000a4011edd0b00416e616c797369732f515241434d536563746f724b65792e6c65616e504b0102140314}
\pessHexLine{000000080000002100c7c58213c4060000e11000001d0000000000000000000000a401efe50b00416e616c797369732f515241434d536563746f7252616e6b2e6c65616e504b0102140314000000080000002100a38771b33d0700003f1200001f0000000000000000000000a401eeec0b00416e616c797369732f515241434d536563746f72536f757263652e6c65616e504b01021403140000000800000021}
\pessHexLine{00cd63782c640600007b100000280000000000000000000000a40168f40b00416e616c797369732f515241434d5369676e6564507265666978457865637574696f6e2e6c65616e504b01021403140000000800000021004bb6aa862a090000c6190000230000000000000000000000a40112fb0b00416e616c797369732f515241434d5369676e6564507265666978576f726b2e6c65616e504b010214031400}
\pessHexLine{00000800000021004642ce8457070000bc1200001f0000000000000000000000a4017d040c00416e616c797369732f515241434d536d616c6c4d6f64756c61722e6c65616e504b0102140314000000080000002100c31c04e60f050000c40c00001f0000000000000000000000a401110c0c00416e616c797369732f515241434d546f74616c417474656d70742e6c65616e504b010214031400000008000000}
\pessHexLine{2100768d58a570070000a7140000230000000000000000000000a4015d110c00416e616c797369732f515241434d546f74616c5072657061726174696f6e2e6c65616e504b01021403140000000800000021005793ae4f2d0500007a0e00001f0000000000000000000000a4010e190c00416e616c797369732f515241434d547269616c50726f647563742e6c65616e504b0102140314000000080000002100}
\pessHexLine{90f584ebcf080000e6190000130000000000000000000000a401781e0c00416e616c797369732f52617465732e6c65616e504b0102140314000000080000002100b0c6d8419e050000231200001f0000000000000000000000a40178270c00416e616c797369732f526174696f6e616c5065737352617465732e6c65616e504b010214031400000008000000210049e8649c9a07000098160000180000000000}
\pessHexLine{000000000000a401532d0c00416e616c797369732f5375626d697373696f6e2e6c65616e504b0102140314000000080000002100d0896d3232060000262400001d0000000000000000000000a40123350c004175646974416c6c6f6361746f72436f6d706f6e656e74732e6c65616e504b0102140314000000080000002100fdaeaa409a0200004b0a0000200000000000000000000000a401903b0c00417564}
\pessHexLine{697446696e6974654162656c69616e436f6c6c6973696f6e2e6c65616e504b01021403140000000800000021002e23889c25030000ba0900001d0000000000000000000000a401683e0c00417564697446696e6974654162656c69616e4578636573732e6c65616e504b010214031400000008000000210020659691820400009f0e0000190000000000000000000000a401c8410c004175646974496e746567}
\pessHexLine{6572486561646c696e652e6c65616e504b0102140314000000080000002100fd617ef9d6010000f50300001a0000000000000000000000a40181460c0041756469744d6f64756c6172576f727374436173652e6c65616e504b01021403140000000800000021000e02826b190e0000944a0000190000000000000000000000a4018f480c004175646974515241434d436f6d706f6e656e74732e6c65616e504b}
\pessHexLine{01021403140000000800000021004081f23780010000e30200001b0000000000000000000000a401df560c004175646974526174696f6e616c5065737352617465732e6c65616e504b01021403140000000800000021004dc6b6a85202000008050000140000000000000000000000a40198580c0041756469745375626d697373696f6e2e6c65616e504b010214031400000008000000210070faedfdf16d00}
\pessHexLine{00e65f0100200000000000000000000000a4011c5b0c0046494e4954455f4142454c49414e5f564552494649434154494f4e2e6a736f6e504b01021403140000000800000021004dbf75b0c4730000a4710100220000000000000000000000a4014bc90c0046494e4954455f434f4c4c4953494f4e5f564552494649434154494f4e2e6a736f6e504b0102140314000000080000002100c10565417e100000d2}
\pessHexLine{320000180000000000000000000000a4014f3d0d00486973746f726963616c2f42697274686461792e6c65616e504b0102140314000000080000002100f16aaa46af0c0000f9240000210000000000000000000000a401034e0d00486973746f726963616c2f4269727468646179416c676f726974686d2e6c65616e504b0102140314000000080000002100f36422a3d1060000221100001b00000000000000}
\pessHexLine{00000000a401f15a0d00486973746f726963616c2f426972746864617942696e2e6c65616e504b0102140314000000080000002100c4a3af6d2f070000b21200001e0000000000000000000000a401fb610d00486973746f726963616c2f42697274686461794275646765742e6c65616e504b0102140314000000080000002100c8761ee621090000eb1700001f0000000000000000000000a40166690d0048}
\pessHexLine{6973746f726963616c2f4269727468646179436f76657265642e6c65616e504b01021403140000000800000021002c491f58f80600007c1200001c0000000000000000000000a401c4720d00486973746f726963616c2f4269727468646179486173682e6c65616e504b0102140314000000080000002100a437403c06040000ae080000200000000000000000000000a401f6790d00486973746f726963616c}
\pessHexLine{2f4269727468646179496e7374616e63652e6c65616e504b01021403140000000800000021006afa6ad1bb0600007b1100001e0000000000000000000000a4013a7e0d00486973746f726963616c2f42697274686461795072696d65732e6c65616e504b0102140314000000080000002100dde0ec7935070000e8120000210000000000000000000000a40131850d00486973746f726963616c2f4269727468}
\pessHexLine{646179526574656e74696f6e2e6c65616e504b0102140314000000080000002100e13388a75f060000651000001c0000000000000000000000a401a58c0d00486973746f726963616c2f42697274686461795363616e2e6c65616e504b0102140314000000080000002100d28201e7030500008b0b00001c0000000000000000000000a4013e930d00486973746f726963616c2f426972746864617954696572}
\pessHexLine{2e6c65616e504b01021403140000000800000021004806976651080000bd1500001d0000000000000000000000a4017b980d00486973746f726963616c2f4269727468646179547269616c2e6c65616e504b0102140314000000080000002100a9244da06b0500008d0f00001d0000000000000000000000a40107a10d00486973746f726963616c2f436f6e637265746544656e73652e6c65616e504b010214}
\pessHexLine{03140000000800000021005c64b806b0040000e40b0000230000000000000000000000a401ada60d00486973746f726963616c2f436f6e637265746544656e7365426f756e64732e6c65616e504b0102140314000000080000002100571b1d13f8040000d80b0000240000000000000000000000a4019eab0d00486973746f726963616c2f436f6e637265746544656e736553616d706c65732e6c65616e504b}
\pessHexLine{0102140314000000080000002100cd69f33306050000eb0c0000220000000000000000000000a401d8b00d00486973746f726963616c2f436f6e637265746544696374696f6e6172792e6c65616e504b0102140314000000080000002100e20dec48a2060000cd0e00001e0000000000000000000000a4011eb60d00486973746f726963616c2f436f6e63726574655072696d65732e6c65616e504b01021403}
\pessHexLine{140000000800000021007a0d2c62fd060000b1120000200000000000000000000000a401fcbc0d00486973746f726963616c2f436f7272656374696f6e4163636573732e6c65616e504b01021403140000000800000021007b85dfecb40500006b0d0000210000000000000000000000a40137c40d00486973746f726963616c2f436f7272656374696f6e436972637569742e6c65616e504b01021403140000}
\pessHexLine{000800000021004119cb3d85090000cb1c00001e0000000000000000000000a4012aca0d00486973746f726963616c2f436f7272656374696f6e52616e6b2e6c65616e504b0102140314000000080000002100d85ec2c2eb0400000d0a00001f0000000000000000000000a401ebd30d00486973746f726963616c2f44656e736552657065746974696f6e2e6c65616e504b0102140314000000080000002100}
\pessHexLine{6a3bd2acbb070000ac130000210000000000000000000000a40113d90d00486973746f726963616c2f44696374696f6e617279416464726573732e6c65616e504b0102140314000000080000002100031a05afc40700002c150000220000000000000000000000a4010de10d00486973746f726963616c2f44696374696f6e617279436f7665726167652e6c65616e504b01021403140000000800000021007a}
\pessHexLine{39833b07060000d4100000250000000000000000000000a40111e90d00486973746f726963616c2f44696374696f6e6172795365636f6e645072696d652e6c65616e504b01021403140000000800000021008cdbae24c0070000f71500001f0000000000000000000000a4015bef0d00486973746f726963616c2f44696374696f6e617279576f7264732e6c65616e504b010214031400000008000000210007}
\pessHexLine{4a037216050000fe0d0000260000000000000000000000a40158f70d00486973746f726963616c2f496e746567657243616e6469646174654c61796f75742e6c65616e504b0102140314000000080000002100a4a4cdb0fb0b00009f270000280000000000000000000000a401b2fc0d00486973746f726963616c2f496e746567657243616e6469646174655265636f766572792e6c65616e504b0102140314}
\pessHexLine{000000080000002100e41decdad003000088080000280000000000000000000000a401f3080e00486973746f726963616c2f496e746567657243616e6469646174655363686564756c652e6c65616e504b0102140314000000080000002100e84f69ff96050000320e0000200000000000000000000000a401090d0e00486973746f726963616c2f496e746567657244656e7365466169722e6c65616e504b01}
\pessHexLine{021403140000000800000021008d28ddd2ac040000cf0b0000260000000000000000000000a401dd120e00486973746f726963616c2f496e746567657244656e7365466169724275646765742e6c65616e504b01021403140000000800000021006baea6e64611000035420000290000000000000000000000a401cd170e00486973746f726963616c2f496e746567657244656e736546616972457865637574}
\pessHexLine{696f6e2e6c65616e504b01021403140000000800000021008547130fb40a0000f41e00002a0000000000000000000000a4015a290e00486973746f726963616c2f496e746567657244656e736546616972506f6c796e6f6d69616c2e6c65616e504b010214031400000008000000210029f7c68329070000b3130000230000000000000000000000a40156340e00486973746f726963616c2f496e7465676572}
\pessHexLine{44656e73654661697252756e2e6c65616e504b01021403140000000800000021002e307dc8d1050000a20f0000230000000000000000000000a401c03b0e00486973746f726963616c2f496e746567657244656e7365496e64657865642e6c65616e504b01021403140000000800000021009670c337d5090000ad1c0000220000000000000000000000a401d2410e00486973746f726963616c2f496e746567}
\pessHexLine{657244656e73654d656d6f72792e6c65616e504b01021403140000000800000021004d16775a140b00001d1f00001f0000000000000000000000a401e74b0e00486973746f726963616c2f496e746567657244656e736552756e2e6c65616e504b0102140314000000080000002100a07eb56e2d050000860c0000210000000000000000000000a40138570e00486973746f726963616c2f496e746567657244}
\pessHexLine{656e736553657475702e6c65616e504b0102140314000000080000002100a125491b5d050000620c0000200000000000000000000000a401a45c0e00486973746f726963616c2f496e746567657244726177436f756e742e6c65616e504b01021403140000000800000021007d8da9ad4a040000470b00001f0000000000000000000000a4013f620e00486973746f726963616c2f496e746567657246616972}
\pessHexLine{426974732e6c65616e504b0102140314000000080000002100cfa11c4a270c000099200000260000000000000000000000a401c6660e00486973746f726963616c2f496e746567657246616972436f6d706f736974696f6e2e6c65616e504b0102140314000000080000002100ba3394c844080000e81c0000230000000000000000000000a40131730e00486973746f726963616c2f496e7465676572466169}
\pessHexLine{724578656375746f722e6c65616e504b010214031400000008000000210056983528db050000430f00001f0000000000000000000000a401b67b0e00486973746f726963616c2f496e7465676572466169724d61696e2e6c65616e504b010214031400000008000000210017eb7f967b08000094180000230000000000000000000000a401ce810e00486973746f726963616c2f496e7465676572466169724f}
\pessHexLine{726967696e616c2e6c65616e504b0102140314000000080000002100f102dafba0060000a3140000220000000000000000000000a4018a8a0e00486973746f726963616c2f496e74656765724661697250726f6772616d2e6c65616e504b010214031400000008000000210088e796d89c08000052190000230000000000000000000000a4016a910e00486973746f726963616c2f496e746567657246616972}
\pessHexLine{53657175656e63652e6c65616e504b010214031400000008000000210027b3f381b0020000d0040000200000000000000000000000a401479a0e00486973746f726963616c2f496e746567657246696e69746552756e2e6c65616e504b010214031400000008000000210038857e15850500004f0d0000210000000000000000000000a401359d0e00486973746f726963616c2f496e746567657246696e6974}
\pessHexLine{65576f726b2e6c65616e504b0102140314000000080000002100f39309a7751100002a350000260000000000000000000000a401f9a20e00486973746f726963616c2f496e7465676572486561646c696e65426174636865732e6c65616e504b01021403140000000800000021008c38bb6c830c0000d5240000260000000000000000000000a401b2b40e00486973746f726963616c2f496e74656765724865}
\pessHexLine{61646c696e654275636b6574732e6c65616e504b0102140314000000080000002100869eb1f5c4060000bb0f0000240000000000000000000000a40179c10e00486973746f726963616c2f496e7465676572486561646c696e6544656e73652e6c65616e504b0102140314000000080000002100146d452bec050000ee0e0000240000000000000000000000a4017fc80e00486973746f726963616c2f496e74}
\pessHexLine{65676572486561646c696e654c696674732e6c65616e504b0102140314000000080000002100c61feb3dfb050000d30f0000240000000000000000000000a401adce0e00486973746f726963616c2f496e7465676572486561646c696e654d61736b732e6c65616e504b0102140314000000080000002100c84402ce86060000a0110000270000000000000000000000a401ead40e00486973746f726963616c}
\pessHexLine{2f496e7465676572486561646c696e654f726967696e616c2e6c65616e504b01021403140000000800000021003ec9d98e75060000d4110000260000000000000000000000a401b5db0e00486973746f726963616c2f496e7465676572486561646c696e6550616464696e672e6c65616e504b01021403140000000800000021005f0201585d0f0000a0350000260000000000000000000000a4016ee20e0048}
\pessHexLine{6973746f726963616c2f496e7465676572486561646c696e655072696d6172792e6c65616e504b0102140314000000080000002100dfa227e4c7060000d1100000270000000000000000000000a4010ff20e00486973746f726963616c2f496e7465676572486561646c696e655265636f766572792e6c65616e504b0102140314000000080000002100e592ac51660a0000b21f000026000000000000000000}
\pessHexLine{0000a4011bf90e00486973746f726963616c2f496e7465676572486561646c696e6553616d706c65722e6c65616e504b0102140314000000080000002100a5a4d594d206000016120000200000000000000000000000a401c5030f00486973746f726963616c2f496e7465676572496e707574576f726b2e6c65616e504b010214031400000008000000210076fe907e2c060000270f00002100000000000000}
\pessHexLine{00000000a401d50a0f00486973746f726963616c2f496e74656765724c6172676544726177732e6c65616e504b01021403140000000800000021005fb320baf2010000180400001f0000000000000000000000a40140110f00486973746f726963616c2f496e74656765724c6172676552756e2e6c65616e504b0102140314000000080000002100da88c9b866050000bc0d0000240000000000000000000000}
\pessHexLine{a4016f130f00486973746f726963616c2f496e74656765724c617267655363686564756c652e6c65616e504b0102140314000000080000002100b84ba3106f07000089140000200000000000000000000000a40117190f00486973746f726963616c2f496e74656765724c6f774d656d6f72792e6c65616e504b010214031400000008000000210000372a3ec407000064140000250000000000000000000000}
\pessHexLine{a401c4200f00486973746f726963616c2f496e74656765724d656173757265644275646765742e6c65616e504b01021403140000000800000021005d84399a2810000018340000230000000000000000000000a401cb280f00486973746f726963616c2f496e74656765724d65617375726564466169722e6c65616e504b0102140314000000080000002100edd4d66a4a170000c15400002c00000000000000}
\pessHexLine{00000000a40134390f00486973746f726963616c2f496e74656765724d6561737572656446616972457865637574696f6e2e6c65616e504b010214031400000008000000210016b94eb9750800005b180000280000000000000000000000a401c8500f00486973746f726963616c2f496e74656765724d65617375726564466169724a6f696e742e6c65616e504b010214031400000008000000210014843300}
\pessHexLine{aa0400006e0b00002a0000000000000000000000a40183590f00486973746f726963616c2f496e74656765724d65617375726564466169725469636b6574732e6c65616e504b0102140314000000080000002100b367abbad107000081130000240000000000000000000000a401755e0f00486973746f726963616c2f496e74656765724d656173757265644a6f696e742e6c65616e504b0102140314000000}
\pessHexLine{080000002100ffd3cb872d06000095100000250000000000000000000000a40188660f00486973746f726963616c2f496e74656765724d656173757265644d656d6f72792e6c65616e504b0102140314000000080000002100259ecc709d0500005c100000230000000000000000000000a401f86c0f00486973746f726963616c2f496e74656765724d65617375726564526561642e6c65616e504b01021403}
\pessHexLine{1400000008000000210085f9d8c2700700003a150000230000000000000000000000a401d6720f00486973746f726963616c2f496e74656765724d656173757265645363616e2e6c65616e504b01021403140000000800000021004113357384080000e1150000270000000000000000000000a401877a0f00486973746f726963616c2f496e74656765724d656173757265645363686564756c652e6c65616e}
\pessHexLine{504b01021403140000000800000021009efa377ef20a0000fd200000270000000000000000000000a40150830f00486973746f726963616c2f496e74656765724f7264696e6172794f766572686561642e6c65616e504b010214031400000008000000210039fd21e6ee0700002f150000240000000000000000000000a401878e0f00486973746f726963616c2f496e74656765724f726967696e616c436f73}
\pessHexLine{74732e6c65616e504b01021403140000000800000021007f7c1a111f090000211b0000250000000000000000000000a401b7960f00486973746f726963616c2f496e74656765724f726967696e616c4d656d6f72792e6c65616e504b0102140314000000080000002100ea404a2e2e0b00004d1e0000220000000000000000000000a40119a00f00486973746f726963616c2f496e746567657250686173654d}
\pessHexLine{656d6f72792e6c65616e504b0102140314000000080000002100f95a8a9e85030000cf080000210000000000000000000000a40187ab0f00486973746f726963616c2f496e74656765725072696d6552616e6b732e6c65616e504b010214031400000008000000210044cfc212be0a0000af220000210000000000000000000000a4014baf0f00486973746f726963616c2f496e74656765725175616e74756d}
\pessHexLine{52756e2e6c65616e504b01021403140000000800000021008edbbb5b1c08000010180000260000000000000000000000a40148ba0f00486973746f726963616c2f496e74656765725175616e74756d5363686564756c652e6c65616e504b0102140314000000080000002100a94af89a22070000b9120000220000000000000000000000a401a8c20f00486973746f726963616c2f496e746567657252616e6b}
\pessHexLine{436f6e74726f6c2e6c65616e504b0102140314000000080000002100f4f17537ed040000a50a00001f0000000000000000000000a4010aca0f00486973746f726963616c2f496e746567657252616e6b447261772e6c65616e504b0102140314000000080000002100b31e2a094f060000820f0000220000000000000000000000a40134cf0f00486973746f726963616c2f496e746567657252616e6b546963}
\pessHexLine{6b6574732e6c65616e504b01021403140000000800000021008e73a4e4fc090000721d0000230000000000000000000000a401c3d50f00486973746f726963616c2f496e746567657252756e5265736f75726365732e6c65616e504b0102140314000000080000002100b84622f606070000a6130000290000000000000000000000a40100e00f00486973746f726963616c2f496e746567657252756e526573}
\pessHexLine{6f75726365734275646765742e6c65616e504b0102140314000000080000002100c2f89d6a950500008c0d00002a0000000000000000000000a4014de70f00486973746f726963616c2f496e746567657252756e5265736f75726365734465636f6465722e6c65616e504b010214031400000008000000210089266f46960300007e0900002c0000000000000000000000a4012aed0f00486973746f72696361}
\pessHexLine{6c2f496e746567657252756e5265736f7572636573456e756d65726174652e6c65616e504b0102140314000000080000002100b7f137b9270a0000121c00002b0000000000000000000000a4010af10f00486973746f726963616c2f496e746567657252756e5265736f7572636573456e76656c6f70652e6c65616e504b0102140314000000080000002100a98852c9f1090000842300002900000000000000}
\pessHexLine{00000000a4017afb0f00486973746f726963616c2f496e746567657252756e5265736f75726365734c6f6f6b75702e6c65616e504b01021403140000000800000021005dad94d8b00a0000c41e00002b0000000000000000000000a401b2051000486973746f726963616c2f496e746567657252756e5265736f75726365734f726967696e616c2e6c65616e504b01021403140000000800000021001af3b9dc}
\pessHexLine{9505000087100000270000000000000000000000a401ab101000486973746f726963616c2f496e746567657252756e5265736f7572636573526561642e6c65616e504b01021403140000000800000021003474cfeffc0d0000a02900002b0000000000000000000000a40185161000486973746f726963616c2f496e746567657252756e5265736f75726365735363686564756c652e6c65616e504b01021403}
\pessHexLine{14000000080000002100ec905e51080b0000992200002b0000000000000000000000a401ca241000486973746f726963616c2f496e746567657252756e5265736f75726365735465726d696e616c2e6c65616e504b010214031400000008000000210085b61380a50b0000bf220000280000000000000000000000a4011b301000486973746f726963616c2f496e746567657252756e5265736f757263657354}
\pessHexLine{726163652e6c65616e504b0102140314000000080000002100fe48c658730500000f0e0000280000000000000000000000a401063c1000486973746f726963616c2f496e746567657252756e5265736f7572636573547269616c2e6c65616e504b010214031400000008000000210088112fe2e503000013090000230000000000000000000000a401bf411000486973746f726963616c2f496e746567657253}
\pessHexLine{63616c61725769647468732e6c65616e504b010214031400000008000000210062b32489240c00001d260000240000000000000000000000a401e5451000486973746f726963616c2f496e7465676572536372617463684d656d6f72792e6c65616e504b0102140314000000080000002100206abc0c670800009f150000220000000000000000000000a4014b521000486973746f726963616c2f496e746567}
\pessHexLine{657253657475704d656d6f72792e6c65616e504b010214031400000008000000210061c553be7f040000650a0000250000000000000000000000a401f25a1000486973746f726963616c2f496e746567657253686f7274457865637574696f6e2e6c65616e504b0102140314000000080000002100b07eb69d67090000c2190000200000000000000000000000a401b45f1000486973746f726963616c2f496e}
\pessHexLine{746567657253686f72744a6f696e2e6c65616e504b0102140314000000080000002100ce11a6c6fe040000880c0000240000000000000000000000a40159691000486973746f726963616c2f496e746567657253686f72745363686564756c652e6c65616e504b0102140314000000080000002100cdb74e35720800009e190000200000000000000000000000a401996e1000486973746f726963616c2f496e}
\pessHexLine{746567657253686f7274576f726b2e6c65616e504b0102140314000000080000002100b91ef4f78303000031070000220000000000000000000000a40149771000486973746f726963616c2f496e7465676572536d616c6c5061646465642e6c65616e504b010214031400000008000000210063ba24654b060000fe0f0000220000000000000000000000a4010c7b1000486973746f726963616c2f496e7465}
\pessHexLine{676572536d616c6c5072656669782e6c65616e504b0102140314000000080000002100f5abe0a9070a0000a61a0000250000000000000000000000a40197811000486973746f726963616c2f496e7465676572536d616c6c5265736f75726365732e6c65616e504b0102140314000000080000002100719debc336050000130c00001f0000000000000000000000a401e18b1000486973746f726963616c2f49}
\pessHexLine{6e7465676572536d616c6c52756e2e6c65616e504b010214031400000008000000210089ca8972780800008c190000210000000000000000000000a40154911000486973746f726963616c2f496e7465676572536f72744d656d6f72792e6c65616e504b01021403140000000800000021000fb779d32b0b000060210000260000000000000000000000a4010b9a1000486973746f726963616c2f496e746567}
\pessHexLine{657253746f726167655363686564756c652e6c65616e504b0102140314000000080000002100acdd2a0c1804000072090000210000000000000000000000a4017aa51000486973746f726963616c2f496e7465676572546170654275646765742e6c65616e504b01021403140000000800000021003d6adeb82d03000041070000220000000000000000000000a401d1a91000486973746f726963616c2f496e}
\pessHexLine{74656765725469636b657441727261792e6c65616e504b0102140314000000080000002100b668712b980700004d150000240000000000000000000000a4013ead1000486973746f726963616c2f496e746567657254696d656f75744d656d6f72792e6c65616e504b0102140314000000080000002100d7c1f028b90800003e170000200000000000000000000000a40118b51000486973746f726963616c2f}
\pessHexLine{496e7465676572576f72644172656e612e6c65616e504b01021403140000000800000021003afc67db4f030000b2060000230000000000000000000000a4010fbe1000486973746f726963616c2f496e7465676572576f7273744361736552756e2e6c65616e504b01021403140000000800000021004cd15865ea1200007f4800001a0000000000000000000000a4019fc11000486973746f726963616c2f4d}
\pessHexLine{61726b6572526561642e6c65616e504b0102140314000000080000002100a0c34ef32c070000ff120000170000000000000000000000a401c1d41000486973746f726963616c2f4d6f64756c61722e6c65616e504b0102140314000000080000002100cb4639627008000094190000200000000000000000000000a40122dc1000486973746f726963616c2f4d6f64756c61724272616e63684c61772e6c6561}
\pessHexLine{6e504b01021403140000000800000021007f5c316d6b050000500f0000230000000000000000000000a401d0e41000486973746f726963616c2f4d6f64756c61724272616e6368526573756c742e6c65616e504b01021403140000000800000021000d5ff9a0310d0000672e00001b0000000000000000000000a4017cea1000486973746f726963616c2f4d6f64756c6172436f73742e6c65616e504b010214}
\pessHexLine{0314000000080000002100356bf12a9208000001170000200000000000000000000000a401e6f71000486973746f726963616c2f4d6f64756c617244656e7365576f726b2e6c65616e504b01021403140000000800000021001e9d15542d080000d6150000220000000000000000000000a401b6001100486973746f726963616c2f4d6f64756c617244656e7365576f726b494f2e6c65616e504b0102140314}
\pessHexLine{000000080000002100f7269fc253080000941400001e0000000000000000000000a40123091100486973746f726963616c2f4d6f64756c61724c6f77576f726b2e6c65616e504b01021403140000000800000021005c92cc682c060000101000001d0000000000000000000000a401b2111100486973746f726963616c2f4d6f64756c61724e61746976652e6c65616e504b0102140314000000080000002100}
\pessHexLine{b0e8e6bf6b08000097180000240000000000000000000000a40119181100486973746f726963616c2f4d6f64756c61724f726967696e616c4d61736b732e6c65616e504b0102140314000000080000002100995047a97e0700004c140000220000000000000000000000a401c6201100486973746f726963616c2f4d6f64756c61724f726967696e616c52756e2e6c65616e504b010214031400000008000000}
\pessHexLine{2100681d54ed210a0000051b00001d0000000000000000000000a40184281100486973746f726963616c2f4d6f64756c61725072656669782e6c65616e504b0102140314000000080000002100cdef4347260b00005a1f0000210000000000000000000000a401e0321100486973746f726963616c2f4d6f64756c6172507265666978576f726b2e6c65616e504b01021403140000000800000021006cfd5366}
\pessHexLine{96050000480e0000210000000000000000000000a401453e1100486973746f726963616c2f4d6f64756c6172576f726b4275646765742e6c65616e504b0102140314000000080000002100387327f48f080000951700001a0000000000000000000000a4011a441100486973746f726963616c2f4e6174697665526561642e6c65616e504b01021403140000000800000021003ce8307e140900006c1e00001e}
\pessHexLine{0000000000000000000000a401e14c1100486973746f726963616c2f4e6f526561645363686564756c652e6c65616e504b010214031400000008000000210050ca45b78f050000e40c00001b0000000000000000000000a40131561100486973746f726963616c2f50616464656444656e73652e6c65616e504b010214031400000008000000210010c096c742050000690c0000220000000000000000000000}
\pessHexLine{a401f95b1100486973746f726963616c2f50616464656444656e7365416d706c6966792e6c65616e504b0102140314000000080000002100f4b9ec66a7060000ed110000230000000000000000000000a4017b611100486973746f726963616c2f50616464656444656e7365456e636f64696e672e6c65616e504b01021403140000000800000021002f903676410700004c1100002100000000000000000000}
\pessHexLine{00a40163681100486973746f726963616c2f50616464656444656e73654578636573732e6c65616e504b01021403140000000800000021000fd83944ec040000cd0b00001b0000000000000000000000a401e36f1100486973746f726963616c2f50616464656453686f72742e6c65616e504b01021403140000000800000021003cc8e549110700006d1100001b0000000000000000000000a4010875110048}
\pessHexLine{6973746f726963616c2f5069766f744163636573732e6c65616e504b0102140314000000080000002100aa5c1393bd0400007b090000220000000000000000000000a401527c1100486973746f726963616c2f5069766f74416363657373416d706c6966792e6c65616e504b0102140314000000080000002100af133abbf2040000900c00001f0000000000000000000000a4014f811100486973746f726963}
\pessHexLine{616c2f5069766f74416363657373436f73742e6c65616e504b0102140314000000080000002100b6c15854af0c0000ce200000200000000000000000000000a4017e861100486973746f726963616c2f5069766f7441636365737345786163742e6c65616e504b01021403140000000800000021009e568d29a8090000c01b0000210000000000000000000000a4016b931100486973746f726963616c2f5069}
\pessHexLine{766f7441636365737346616d696c792e6c65616e504b010214031400000008000000210006b1b883bf050000ea0d0000200000000000000000000000a401529d1100486973746f726963616c2f5069766f744163636573734c696674732e6c65616e504b010214031400000008000000210073554cd0e10a00008a1e00001f0000000000000000000000a4014fa31100486973746f726963616c2f5069766f74}
\pessHexLine{416363657373506169722e6c65616e504b0102140314000000080000002100280ba4d5900a0000b31d0000220000000000000000000000a4016dae1100486973746f726963616c2f5069766f7441636365737353616d706c65722e6c65616e504b01021403140000000800000021004934d365dd040000c20b00001b0000000000000000000000a4013db91100486973746f726963616c2f5069766f744c6162}
\pessHexLine{656c732e6c65616e504b010214031400000008000000210042cb91be62040000390b00001b0000000000000000000000a40153be1100486973746f726963616c2f5072696d654c6162656c732e6c65616e504b01021403140000000800000021004b006946610300006d0700001d0000000000000000000000a401eec21100486973746f726963616c2f52657369647565426f756e64732e6c65616e504b0102}
\pessHexLine{14031400000008000000210016d72fab50070000781100001e0000000000000000000000a4018ac61100486973746f726963616c2f526573696475654275636b6574732e6c65616e504b0102140314000000080000002100ba813b94550700000c1200001d0000000000000000000000a40116ce1100486973746f726963616c2f5265736964756546616d696c792e6c65616e504b0102140314000000080000}
\pessHexLine{00210054f89f910d08000003130000250000000000000000000000a401a6d51100486973746f726963616c2f5265736964756546616d696c79436f7665726167652e6c65616e504b0102140314000000080000002100be7442674a0a0000ba1b0000220000000000000000000000a401f6dd1100486973746f726963616c2f5265736964756546616d696c7944656e73652e6c65616e504b0102140314000000}
\pessHexLine{080000002100d45618c5de030000970700001e0000000000000000000000a40180e81100486973746f726963616c2f5265736964756550616464696e672e6c65616e504b01021403140000000800000021009f42a50f9c0700004f1300001c0000000000000000000000a4019aec1100486973746f726963616c2f5265736964756551756572792e6c65616e504b010214031400000008000000210011014fc1}
\pessHexLine{0e0a00006d1c00001d0000000000000000000000a40170f41100486973746f726963616c2f53696d706c6553616d706c65722e6c65616e504b0102140314000000080000002100faad26fb4f0600008b0e00001d0000000000000000000000a401b9fe1100486973746f726963616c2f536d616c6c4f726967696e616c2e6c65616e504b0102140314000000080000002100023717e355070000d31000001d00}
\pessHexLine{00000000000000000000a40143051200486973746f726963616c2f536d616c6c5363686564756c652e6c65616e504b01021403140000000800000021008be03a9d38050000810b0000180000000000000000000000a401d30c1200486973746f726963616c2f54726164656f66662e6c65616e504b010214031400000008000000210038625d4918090000561800001f0000000000000000000000a401411212}
\pessHexLine{00486973746f726963616c2f5472756e63617465644c6162656c732e6c65616e504b01021403140000000800000021005109777ba2060000b3100000240000000000000000000000a401961b1200486973746f726963616c2f57696e646f77436170706564436f7665726167652e6c65616e504b0102140314000000080000002100631e93da64080000b7160000240000000000000000000000a4017a221200}
\pessHexLine{486973746f726963616c2f57696e646f7743617070656448616c66546573742e6c65616e504b01021403140000000800000021007e7f20b1da0400006d0a0000220000000000000000000000a401202b1200486973746f726963616c2f57696e646f7743617070656448616c7665732e6c65616e504b0102140314000000080000002100858ca13f2b0500002a0d0000220000000000000000000000a4013a30}
\pessHexLine{1200486973746f726963616c2f57696e646f774361707065644c6f6f6b75702e6c65616e504b010214031400000008000000210031c87a75a30700008a120000210000000000000000000000a401a5351200486973746f726963616c2f57696e646f774361707065645069766f742e6c65616e504b0102140314000000080000002100142de1ef020c00006e240000240000000000000000000000a401873d12}
\pessHexLine{00486973746f726963616c2f57696e646f7743617070656452656c6174696f6e2e6c65616e504b0102140314000000080000002100d123233aaa050000790f0000210000000000000000000000a401cb491200486973746f726963616c2f57696e646f774361707065645369676e732e6c65616e504b0102140314000000080000002100168090918808000022180000220000000000000000000000a401b44f}
\pessHexLine{1200486973746f726963616c2f57696e646f774361707065645461626c65732e6c65616e504b0102140314000000080000002100fd431a5fe9080000511b0000220000000000000000000000a4017c581200486973746f726963616c2f57696e646f774361707065645461726765742e6c65616e504b010214031400000008000000210001736b8eae07000008150000260000000000000000000000a401a561}
\pessHexLine{1200486973746f726963616c2f57696e646f77436170706564546573744275646765742e6c65616e504b01021403140000000800000021005a186644b40400004d0b0000220000000000000000000000a40197691200486973746f726963616c2f57696e646f774361707065645468697264732e6c65616e504b0102140314000000080000002100f052246f5d0e0000e02c00001d0000000000000000000000}
\pessHexLine{a4018b6e1200486973746f726963616c2f57696e646f77436f6d706172652e6c65616e504b0102140314000000080000002100b579b2def80a0000692300001b0000000000000000000000a401237d1200486973746f726963616c2f57696e646f7744656e73652e6c65616e504b01021403140000000800000021004740aac082080000c71800001d0000000000000000000000a40154881200486973746f72}
\pessHexLine{6963616c2f57696e646f77457261737572652e6c65616e504b0102140314000000080000002100bdc36408d20600001e1300001d0000000000000000000000a40111911200486973746f726963616c2f57696e646f77466163746f72732e6c65616e504b01021403140000000800000021009fdae8a1590c00005c280000230000000000000000000000a4011e981200486973746f726963616c2f57696e646f}
\pessHexLine{77466163746f72734e61746976652e6c65616e504b01021403140000000800000021004b369467e20d0000a82d00001c0000000000000000000000a401b8a41200486973746f726963616c2f57696e646f7748616c7665732e6c65616e504b010214031400000008000000210096cc51a8e9080000bc1800001d0000000000000000000000a401d4b21200486973746f726963616c2f57696e646f774d6f6475}
\pessHexLine{6c61722e6c65616e504b010214031400000008000000210098d91749e70700008f1500001e0000000000000000000000a401f8bb1200486973746f726963616c2f57696e646f774f726967696e616c2e6c65616e504b0102140314000000080000002100ce8b2d3db9090000441a00001e0000000000000000000000a4011bc41200486973746f726963616c2f57696e646f775265636f766572792e6c65616e}
\pessHexLine{504b0102140314000000080000002100636a29c90b090000871b0000230000000000000000000000a40110ce1200486973746f726963616c2f57696e646f77536561726368436972637569742e6c65616e504b01021403140000000800000021004bb705860e0a00002c2100001b0000000000000000000000a4015cd71200486973746f726963616c2f57696e646f77536d616c6c2e6c65616e504b01021403}
\pessHexLine{14000000080000002100c5b7fae5fd080000871900001d0000000000000000000000a401a3e11200486973746f726963616c2f57696e646f775469636b6574732e6c65616e504b0102140314000000080000002100205d50be3f060000141000001f0000000000000000000000a401dbea1200486973746f726963616c2f57696e646f7756616c6964617465642e6c65616e504b010214031400000008000000}
\pessHexLine{210073bc48e6479f000030f20100220000000000000000000000a40157f11200494e54454745525f484541444c494e455f564552494649434154494f4e2e6a736f6e504b0102140314000000080000002100b003694efe07000025140000140000000000000000000000a401de901300496e7465676572486561646c696e652e6c65616e504b0102140314000000080000002100556309ddf5070000cd180000}
\pessHexLine{150000000000000000000000a4010e991300496e7465676572576f727374436173652e6c65616e504b0102140314000000080000002100f92f44819e010000b3020000110000000000000000000000a40136a113004b65726e656c5265706c61792e6c65616e504b0102140314000000080000002100edcf861d1a050000630e0000180000000000000000000000a40103a313004b65726e656c5265706c6179}
\pessHexLine{436c6f737572652e6c65616e504b0102140314000000080000002100cf548c7648e5000059b502001e0000000000000000000000a40153a813004d41494e5f524553554c54535f564552494649434154494f4e2e6a736f6e504b0102140314000000080000002100e98b1575689b0000d9da01001e0000000000000000000000a401d78d14004d4f44554c41525f395f32355f564552494649434154494f4e2e}
\pessHexLine{6a736f6e504b0102140314000000080000002100960beb952e0b0000ae210000150000000000000000000000a4017b2915004d6f64756c6172576f727374436173652e6c65616e504b010214031400000008000000210082aebe0e121c000061690000190000000000000000000000a401dc3415005045535350726f6f662f44696374696f6e6172792e6c65616e504b01021403140000000800000021003af5}
\pessHexLine{0f159a1200007b490000150000000000000000000000a401255115005045535350726f6f662f4669626572732e6c65616e504b010214031400000008000000210004e30eaae5060000e9110000160000000000000000000000a401f26315005045535350726f6f662f496e74656765722e6c65616e504b0102140314000000080000002100a23e36de230300000a0f0000140000000000000000000000a4010b}
\pessHexLine{6b1500515241434d436f6d706f6e656e74732e6c65616e504b0102140314000000080000002100ff7bdd3a67d9000098e80200220000000000000000000000a401606e1500515241434d5f434f4d504f4e454e54535f564552494649434154494f4e2e6a736f6e504b01021403140000000800000021002b380f0a33020000b5040000250000000000000000000000a40107481600524154494f4e414c5f5045}
\pessHexLine{53535f52415445535f564552494649434154494f4e2e6a736f6e504b01021403140000000800000021000f0efe5b7902000078050000090000000000000000000000a4017d4a1600524541444d452e6d64504b0102140314000000080000002100d0ed4d2819000000190000000e0000000000000000000000a4011d4d16006c65616e2d746f6f6c636861696e504b0102140314000000080000002100d93800}
\pessHexLine{4410080000181e0000200000000000000000000000a401624d1600757073747265616d2f504553532f41494741726974686d657469632e6c65616e504b0102140314000000080000002100cf798f3ae5110000924e00001c0000000000000000000000a401b0551600757073747265616d2f504553532f4149474e61746976652e6c65616e504b0102140314000000080000002100feae9a71e20300008b0a00}
\pessHexLine{00270000000000000000000000a401cf671600757073747265616d2f504553532f416c676f726974686d436f6d706f736974696f6e2e6c65616e504b0102140314000000080000002100dcbe9119b7050000ca110000230000000000000000000000a401f66b1600757073747265616d2f504553532f416d706c69747564654c6f6164696e672e6c65616e504b0102140314000000080000002100116bbfaaf1}
\pessHexLine{0400001d0f0000260000000000000000000000a401ee711600757073747265616d2f504553532f416e676c6543697263756974496e76657273652e6c65616e504b0102140314000000080000002100276ac2fa0e0800002e1c0000230000000000000000000000a40123771600757073747265616d2f504553532f42696e4879627269644261636b656e642e6c65616e504b0102140314000000080000002100}
\pessHexLine{f1de2c1e9a0b00000a2c00002c0000000000000000000000a401727f1600757073747265616d2f504553532f42696e4879627269644261636b656e645265736f75726365732e6c65616e504b0102140314000000080000002100fabaf66e2e030000cf0a0000250000000000000000000000a401568b1600757073747265616d2f504553532f42696e4879627269645265736f75726365732e6c65616e504b01}
\pessHexLine{02140314000000080000002100f3f4dc88f8070000be190000220000000000000000000000a401c78e1600757073747265616d2f504553532f42696e4879627269645365617263682e6c65616e504b0102140314000000080000002100de188fca17060000e8130000240000000000000000000000a401ff961600757073747265616d2f504553532f42696e4d656173757265644465636f64652e6c65616e50}
\pessHexLine{4b01021403140000000800000021000e23c34d91080000c11c0000210000000000000000000000a401589d1600757073747265616d2f504553532f42696e576f72644465636f6465722e6c65616e504b010214031400000008000000210042eaee1c6d0900005e2200001d0000000000000000000000a40128a61600757073747265616d2f504553532f42696e576f72644b65792e6c65616e504b0102140314}
\pessHexLine{0000000800000021003a6c8f7bd70900006b240000230000000000000000000000a401d0af1600757073747265616d2f504553532f42696e576f72645072656469636174652e6c65616e504b01021403140000000800000021009957afa8060700005e1900002c0000000000000000000000a401e8b91600757073747265616d2f504553532f42696e576f72645072656469636174655265736f75726365732e}
\pessHexLine{6c65616e504b0102140314000000080000002100d7237ebfbe050000c4110000270000000000000000000000a40138c11600757073747265616d2f504553532f42696e6172795265736f75726365426f756e64732e6c65616e504b01021403140000000800000021001dce7faedb0a0000a02c0000210000000000000000000000a4013bc71600757073747265616d2f504553532f426f6f6c65616e436c6561}
\pessHexLine{6e75702e6c65616e504b0102140314000000080000002100ae53387ecd0d0000b9320000220000000000000000000000a40155d21600757073747265616d2f504553532f426f6f6c65616e436f6d70696c65722e6c65616e504b0102140314000000080000002100f83fd9f7b50d0000e22d00001c0000000000000000000000a40162e01600757073747265616d2f504553532f4361727279436f72652e6c65}
\pessHexLine{616e504b0102140314000000080000002100675bfb3e420600006f140000290000000000000000000000a40151ee1600757073747265616d2f504553532f436c6173736963616c436f6d7061637443686f6963652e6c65616e504b010214031400000008000000210008d363fced0c0000ff3900002e0000000000000000000000a401daf41600757073747265616d2f504553532f436c6173736963616c436f}
\pessHexLine{6d70616374506f737470726f636573732e6c65616e504b010214031400000008000000210077856ac8540a000060210000270000000000000000000000a40113021700757073747265616d2f504553532f436c6173736963616c436f6f7264696e617465732e6c65616e504b0102140314000000080000002100601bd388fd040000d31200002a0000000000000000000000a401ac0c1700757073747265616d}
\pessHexLine{2f504553532f436c6173736963616c436f726543616e646964617465732e6c65616e504b0102140314000000080000002100de5412e4be070000d41600002c0000000000000000000000a401f1111700757073747265616d2f504553532f436c6173736963616c436f7265436f6e737472756374696f6e2e6c65616e504b01021403140000000800000021007a23d210d90800003f2400002400000000000000}
\pessHexLine{00000000a401f9191700757073747265616d2f504553532f436c6173736963616c436f7265446174612e6c65616e504b0102140314000000080000002100a537173d3f080000da210000290000000000000000000000a40114231700757073747265616d2f504553532f436c6173736963616c4379636c696350726f6772616d2e6c65616e504b0102140314000000080000002100b41aa70dd7070000c42600}
\pessHexLine{00300000000000000000000000a4019a2b1700757073747265616d2f504553532f436c6173736963616c4465736372697074696f6e5472616e73706f72742e6c65616e504b01021403140000000800000021003aefec2e6e060000a8130000270000000000000000000000a401bf331700757073747265616d2f504553532f436c6173736963616c456e756d65726174696f6e2e6c65616e504b010214031400}
\pessHexLine{000008000000210010eada6427060000eb2000002a0000000000000000000000a401723a1700757073747265616d2f504553532f436c6173736963616c46616d696c795265636f766572792e6c65616e504b0102140314000000080000002100d98c200bbd04000025100000270000000000000000000000a401e1401700757073747265616d2f504553532f436c6173736963616c46697865644c6f6f6b7570}
\pessHexLine{2e6c65616e504b010214031400000008000000210058e49aefc20c0000b63600002e0000000000000000000000a401e3451700757073747265616d2f504553532f436c6173736963616c4b65726e656c436f6e737472756374696f6e2e6c65616e504b010214031400000008000000210055b8d49606090000f92100002a0000000000000000000000a401f1521700757073747265616d2f504553532f436c61}
\pessHexLine{73736963616c4b65726e656c5265636f766572792e6c65616e504b0102140314000000080000002100d542aa5b63080000162c00002b0000000000000000000000a4013f5c1700757073747265616d2f504553532f436c6173736963616c4b65726e656c5472616e73706f72742e6c65616e504b01021403140000000800000021009129a9ecd70a000034270000240000000000000000000000a401eb641700}
\pessHexLine{757073747265616d2f504553532f436c6173736963616c4f72646572696e672e6c65616e504b0102140314000000080000002100e1b78f28d2050000dd1100002b0000000000000000000000a40104701700757073747265616d2f504553532f436c6173736963616c4f7264696e61727950726f6772616d2e6c65616e504b0102140314000000080000002100d1da36643a0d00000b39000024000000000000}
\pessHexLine{0000000000a4011f761700757073747265616d2f504553532f436c6173736963616c5265636f766572792e6c65616e504b010214031400000008000000210054a8e9bab70b000065330000300000000000000000000000a4019b831700757073747265616d2f504553532f436c6173736963616c5374727563747572616c41726974686d657469632e6c65616e504b0102140314000000080000002100409b68}
\pessHexLine{72f602000006080000240000000000000000000000a401a08f1700757073747265616d2f504553532f436c65616e426974456d62656464696e672e6c65616e504b01021403140000000800000021002405027d36110000bd490000290000000000000000000000a401d8921700757073747265616d2f504553532f436f656666696369656e7450726f6772616d536166652e6c65616e504b0102140314000000}
\pessHexLine{0800000021006e3d925dd01200000e520000270000000000000000000000a40155a41700757073747265616d2f504553532f436f656666696369656e745361666554726163652e6c65616e504b010214031400000008000000210036b221dc400700004d140000220000000000000000000000a4016ab71700757073747265616d2f504553532f436f6d7061637442697453706c69742e6c65616e504b010214}
\pessHexLine{031400000008000000210091cb2c3dfb060000031f0000260000000000000000000000a401eabe1700757073747265616d2f504553532f436f6d70616374426f756e64617279576f72642e6c65616e504b0102140314000000080000002100fc2e601dae0f00005b3c0000220000000000000000000000a40129c61700757073747265616d2f504553532f436f6d70616374426f7853706c69742e6c65616e50}
\pessHexLine{4b010214031400000008000000210036ef4efab606000000120000200000000000000000000000a40117d61700757073747265616d2f504553532f436f6d706163744275646765742e6c65616e504b010214031400000008000000210068493e98b70b000072280000240000000000000000000000a4010bdd1700757073747265616d2f504553532f436f6d7061637444696374696f6e6172792e6c65616e50}
\pessHexLine{4b0102140314000000080000002100162af2d971070000ba1b0000290000000000000000000000a40104e91700757073747265616d2f504553532f436f6d70616374456e756d65726174696f6e436f73742e6c65616e504b010214031400000008000000210096c3cf7975060000d1150000290000000000000000000000a401bcf01700757073747265616d2f504553532f436f6d7061637445786563757469}
\pessHexLine{6f6e426f756e64732e6c65616e504b010214031400000008000000210042d9e1a0870500009b120000250000000000000000000000a40178f71700757073747265616d2f504553532f436f6d7061637448796272696450686173652e6c65616e504b0102140314000000080000002100cab5945b8902000001090000290000000000000000000000a40142fd1700757073747265616d2f504553532f436f6d70}
\pessHexLine{6163744879627269645265736f75726365732e6c65616e504b0102140314000000080000002100d1b388f50c050000c40f0000260000000000000000000000a40112001800757073747265616d2f504553532f436f6d706163744879627269645365617263682e6c65616e504b0102140314000000080000002100faef608d52070000431800002b0000000000000000000000a4016205180075707374726561}
\pessHexLine{6d2f504553532f436f6d706163744d65617375726564457865637574696f6e2e6c65616e504b01021403140000000800000021008b696f5bf2030000df0b0000270000000000000000000000a401fd0c1800757073747265616d2f504553532f436f6d7061637450726570726f63657373696e672e6c65616e504b01021403140000000800000021007a91d967ff060000171600002300000000000000000000}
\pessHexLine{00a40134111800757073747265616d2f504553532f436f6d70616374526967687452616e6b2e6c65616e504b01021403140000000800000021001ec3b261a307000007190000290000000000000000000000a40174181800757073747265616d2f504553532f436f6d70616374536561726368457865637574696f6e2e6c65616e504b01021403140000000800000021009f519c488b0800000b230000280000}
\pessHexLine{000000000000000000a4015e201800757073747265616d2f504553532f436f6d70616374576f726441726974686d657469632e6c65616e504b0102140314000000080000002100e46009aa6706000036160000210000000000000000000000a4012f291800757073747265616d2f504553532f436f6d70616374576f72644b65792e6c65616e504b01021403140000000800000021004a2d7c8f35090000d420}
\pessHexLine{0000270000000000000000000000a401d52f1800757073747265616d2f504553532f436f6d70616374576f72645072656469636174652e6c65616e504b01021403140000000800000021001d8c663e75080000831c0000300000000000000000000000a4014f391800757073747265616d2f504553532f436f6d70616374576f72645072656469636174655265736f75726365732e6c65616e504b0102140314}
\pessHexLine{000000080000002100697450b66209000017200000240000000000000000000000a40112421800757073747265616d2f504553532f436f6d70616374576f72645365617263682e6c65616e504b01021403140000000800000021005c573c19470800000c220000230000000000000000000000a401b64b1800757073747265616d2f504553532f436f6d70616374576f726457696474682e6c65616e504b0102}
\pessHexLine{140314000000080000002100aaedd6b47a070000c8190000230000000000000000000000a4013e541800757073747265616d2f504553532f436f7265416c676f726974686d4c61772e6c65616e504b0102140314000000080000002100222c75038b050000de120000280000000000000000000000a401f95b1800757073747265616d2f504553532f436f7265436f756e74696e675472616e73706f72742e6c}
\pessHexLine{65616e504b0102140314000000080000002100cf1127adbb0a0000932d00001b0000000000000000000000a401ca611800757073747265616d2f504553532f436f7265456467652e6c65616e504b010214031400000008000000210012ae3403ac070000151b00001d0000000000000000000000a401be6c1800757073747265616d2f504553532f436f726546616d696c792e6c65616e504b01021403140000}
\pessHexLine{000800000021000fba5df4550d00000f300000290000000000000000000000a401a5741800757073747265616d2f504553532f436f726546616d696c79436f6e737472756374696f6e2e6c65616e504b0102140314000000080000002100661f9807b50a00005c290000240000000000000000000000a40141821800757073747265616d2f504553532f436f726546616d696c79556e69666f726d2e6c65616e}
\pessHexLine{504b0102140314000000080000002100780191cd650c000095310000200000000000000000000000a401388d1800757073747265616d2f504553532f436f7265506172746974696f6e2e6c65616e504b01021403140000000800000021007c04c1d309080000ee1c0000250000000000000000000000a401db991800757073747265616d2f504553532f436f7265506172746974696f6e436861696e2e6c6561}
\pessHexLine{6e504b0102140314000000080000002100270fcb5d95070000cc190000240000000000000000000000a40127a21800757073747265616d2f504553532f436f7265506172746974696f6e537465702e6c65616e504b0102140314000000080000002100d12661909407000045180000260000000000000000000000a401fea91800757073747265616d2f504553532f436f726550726f64756374456e636f6469}
\pessHexLine{6e672e6c65616e504b01021403140000000800000021000a726da2020f0000cd3a0000280000000000000000000000a401d6b11800757073747265616d2f504553532f436f72655265736f75726365457865637574696f6e2e6c65616e504b01021403140000000800000021006e28869c5c0c000077330000250000000000000000000000a4011ec11800757073747265616d2f504553532f436f7265526573}
\pessHexLine{6f757263655769647468732e6c65616e504b0102140314000000080000002100026c2d58a6050000e7190000280000000000000000000000a401bdcd1800757073747265616d2f504553532f436f756e74656444696374696f6e617279436f73742e6c65616e504b01021403140000000800000021003c28cfb5710b000048290000240000000000000000000000a401a9d31800757073747265616d2f504553}
\pessHexLine{532f436f756e74696e674175746f6d61746f6e2e6c65616e504b01021403140000000800000021002f5603a1970c0000552b0000260000000000000000000000a4015cdf1800757073747265616d2f504553532f436f756e74696e6742697441646469746976652e6c65616e504b0102140314000000080000002100012fbb0da80400005e0c0000240000000000000000000000a40137ec1800757073747265}
\pessHexLine{616d2f504553532f436f756e74696e674269744272696467652e6c65616e504b0102140314000000080000002100f5724c385a080000c2200000230000000000000000000000a40121f11800757073747265616d2f504553532f436f756e74696e6742697453706c69742e6c65616e504b01021403140000000800000021004fad8814f4080000b31c00001e0000000000000000000000a401bcf91800757073}
\pessHexLine{747265616d2f504553532f436f756e74696e67426f782e6c65616e504b0102140314000000080000002100a031a5ed3e030000f7090000240000000000000000000000a401ec021900757073747265616d2f504553532f436f756e74696e67426f78417070656e642e6c65616e504b01021403140000000800000021008b13bd7925090000431d00001f0000000000000000000000a4016c0619007570737472}
\pessHexLine{65616d2f504553532f436f756e74696e67436f73742e6c65616e504b0102140314000000080000002100d06e65c12c100000b8430000210000000000000000000000a401ce0f1900757073747265616d2f504553532f436f756e74696e674379636c69632e6c65616e504b01021403140000000800000021007545b18bf80c00006e320000210000000000000000000000a40139201900757073747265616d2f}
\pessHexLine{504553532f436f756e74696e674469676974732e6c65616e504b010214031400000008000000210013287b1636120000ad460000230000000000000000000000a401702d1900757073747265616d2f504553532f436f756e74696e67456e636f64696e672e6c65616e504b010214031400000008000000210012a309de3f050000b0120000290000000000000000000000a401e73f1900757073747265616d2f}
\pessHexLine{504553532f436f756e74696e674f7264696e6172794272696467652e6c65616e504b010214031400000008000000210020b311bae00500005b140000250000000000000000000000a4016d451900757073747265616d2f504553532f436f756e74696e6752616e6b6572436f73742e6c65616e504b01021403140000000800000021004db76e013b060000b8110000230000000000000000000000a401904b19}
\pessHexLine{00757073747265616d2f504553532f436f756e74696e675265736f757263652e6c65616e504b0102140314000000080000002100ef61cbccce0a0000b6210000230000000000000000000000a4010c521900757073747265616d2f504553532f436f756e74696e6757656967687465642e6c65616e504b0102140314000000080000002100e9f44b298d0500005e0e0000200000000000000000000000a4011b}
\pessHexLine{5d1900757073747265616d2f504553532f4379636c696350616464696e672e6c65616e504b0102140314000000080000002100a2c34f396108000042180000220000000000000000000000a401e6621900757073747265616d2f504553532f4379636c6963526564756374696f6e2e6c65616e504b01021403140000000800000021009745b484e40700009c190000270000000000000000000000a401876b19}
\pessHexLine{00757073747265616d2f504553532f4379636c69635265736f757263655769647468732e6c65616e504b01021403140000000800000021000bcc719c610f0000753c0000240000000000000000000000a401b0731900757073747265616d2f504553532f44656e7365416c676f726974686d42696e2e6c65616e504b0102140314000000080000002100c8d22f51240700000e1600002d000000000000000000}
\pessHexLine{0000a40153831900757073747265616d2f504553532f44656e7365416c676f726974686d42696e457865637574696f6e2e6c65616e504b0102140314000000080000002100f71c06bb310b0000fc2500002c0000000000000000000000a401c28a1900757073747265616d2f504553532f44656e7365416c676f726974686d42696e506879736963616c2e6c65616e504b010214031400000008000000210065}
\pessHexLine{f283246e090000ae1e0000290000000000000000000000a4013d961900757073747265616d2f504553532f44656e7365416c676f726974686d42696e54726163652e6c65616e504b010214031400000008000000210041a23e35430700002e170000250000000000000000000000a401f29f1900757073747265616d2f504553532f44656e7365416c676f726974686d436f73742e6c65616e504b0102140314}
\pessHexLine{000000080000002100aa73550f3a05000034100000270000000000000000000000a40178a71900757073747265616d2f504553532f44656e7365416c676f726974686d4379636c69632e6c65616e504b010214031400000008000000210019633b81de0300001d0a00002f0000000000000000000000a401f7ac1900757073747265616d2f504553532f44656e7365416c676f726974686d44696374696f6e61}
\pessHexLine{7279436f73742e6c65616e504b01021403140000000800000021003483af39490a000033210000270000000000000000000000a40122b11900757073747265616d2f504553532f44656e7365416c676f726974686d4469726563742e6c65616e504b01021403140000000800000021004bfcb15eda0d0000cc320000290000000000000000000000a401b0bb1900757073747265616d2f504553532f44656e73}
\pessHexLine{65416c676f726974686d44697374696e63742e6c65616e504b010214031400000008000000210060d6e8ffde0b00000e2b0000290000000000000000000000a401d1c91900757073747265616d2f504553532f44656e7365416c676f726974686d456e64546f456e642e6c65616e504b0102140314000000080000002100e31c5c96120a0000512500002a0000000000000000000000a401f6d5190075707374}
\pessHexLine{7265616d2f504553532f44656e7365416c676f726974686d457865637574696f6e2e6c65616e504b0102140314000000080000002100e54dd4d14f090000e1230000270000000000000000000000a40150e01900757073747265616d2f504553532f44656e7365416c676f726974686d4669626572732e6c65616e504b01021403140000000800000021001e8a8c752f0600009a120000280000000000000000}
\pessHexLine{000000a401e4e91900757073747265616d2f504553532f44656e7365416c676f726974686d466f72776172642e6c65616e504b01021403140000000800000021000049768690070000f1160000250000000000000000000000a40159f01900757073747265616d2f504553532f44656e7365416c676f726974686d46756c6c2e6c65616e504b010214031400000008000000210023ab2dd70607000015170000}
\pessHexLine{240000000000000000000000a4012cf81900757073747265616d2f504553532f44656e7365416c676f726974686d4c61772e6c65616e504b0102140314000000080000002100aa5f46702f0a00008e250000280000000000000000000000a40174ff1900757073747265616d2f504553532f44656e7365416c676f726974686d4d6978747572652e6c65616e504b0102140314000000080000002100a2e54abe}
\pessHexLine{10080000f21b00002b0000000000000000000000a401e9091a00757073747265616d2f504553532f44656e7365416c676f726974686d506172616d65746572732e6c65616e504b01021403140000000800000021004392df9668030000fc0a00002f0000000000000000000000a40142121a00757073747265616d2f504553532f44656e7365416c676f726974686d50726570726f63657373436f73742e6c65}
\pessHexLine{616e504b0102140314000000080000002100d8fb380ddf0500001f1100002e0000000000000000000000a401f7151a00757073747265616d2f504553532f44656e7365416c676f726974686d52616e6b457865637574696f6e2e6c65616e504b0102140314000000080000002100da3348c1ca030000000a00002b0000000000000000000000a401221c1a00757073747265616d2f504553532f44656e736541}
\pessHexLine{6c676f726974686d52616e6b4f7261636c652e6c65616e504b01021403140000000800000021001c15aa8c480a0000ce1e0000270000000000000000000000a40135201a00757073747265616d2f504553532f44656e7365416c676f726974686d52616e6b65642e6c65616e504b01021403140000000800000021008600b20d8c0a0000d52300002a0000000000000000000000a401c22a1a00757073747265}
\pessHexLine{616d2f504553532f44656e7365416c676f726974686d52656a656374696f6e2e6c65616e504b01021403140000000800000021000e35b8f35d0a00003e210000300000000000000000000000a40196351a00757073747265616d2f504553532f44656e7365416c676f726974686d53616d706c65457865637574696f6e2e6c65616e504b010214031400000008000000210016c92c8f8b110000244300002900}
\pessHexLine{00000000000000000000a40141401a00757073747265616d2f504553532f44656e7365416c676f726974686d53616d706c696e672e6c65616e504b01021403140000000800000021001f01ba06e3080000c21d0000250000000000000000000000a40113521a00757073747265616d2f504553532f44656e7365416c676f726974686d546170652e6c65616e504b0102140314000000080000002100fdc126b2}
\pessHexLine{cc060000dc150000250000000000000000000000a401395b1a00757073747265616d2f504553532f44656e7365416c676f726974686d547269652e6c65616e504b0102140314000000080000002100f82ce37a670b0000a22400001b0000000000000000000000a40148621a00757073747265616d2f504553532f44656e736542696e2e6c65616e504b0102140314000000080000002100244656d191090000}
\pessHexLine{f0230000230000000000000000000000a401e86d1a00757073747265616d2f504553532f44656e73654879627269645072696d652e6c65616e504b01021403140000000800000021005d997ac79f080000c22100002c0000000000000000000000a401ba771a00757073747265616d2f504553532f44656e73654879627269645072696d655265736f75726365732e6c65616e504b0102140314000000080000}
\pessHexLine{0021005b06f28ba0090000a12b0000270000000000000000000000a401a3801a00757073747265616d2f504553532f44656e73654879627269645265736f75726365732e6c65616e504b0102140314000000080000002100093c5a32050900004c210000210000000000000000000000a401888a1a00757073747265616d2f504553532f44656e736548796272696452756e2e6c65616e504b01021403140000}
\pessHexLine{00080000002100fcd03b5b4b120000bb580000230000000000000000000000a401cc931a00757073747265616d2f504553532f44656e736548796272696453706163652e6c65616e504b0102140314000000080000002100c31d1ffe03030000ed070000240000000000000000000000a40158a61a00757073747265616d2f504553532f44656e736553616d706c6572436f696e732e6c65616e504b01021403}
\pessHexLine{140000000800000021003ae1175be602000002070000230000000000000000000000a4019da91a00757073747265616d2f504553532f44656e73655469636b6574436f696e732e6c65616e504b0102140314000000080000002100d4e3946ee9110000a4540000210000000000000000000000a401c4ac1a00757073747265616d2f504553532f44656e736557686f6c65436f73742e6c65616e504b01021403}
\pessHexLine{1400000008000000210015879aad8309000029240000220000000000000000000000a401ecbe1a00757073747265616d2f504553532f446972656374426974426f756e64732e6c65616e504b01021403140000000800000021001dc28a8198080000f3210000200000000000000000000000a401afc81a00757073747265616d2f504553532f44697265637442697452616e6b2e6c65616e504b010214031400}
\pessHexLine{000008000000210093cb7629750d00008a3f0000260000000000000000000000a40185d11a00757073747265616d2f504553532f446972656374436c6173736963616c436f73742e6c65616e504b01021403140000000800000021000188b28598050000ca100000260000000000000000000000a4013edf1a00757073747265616d2f504553532f4469726563744879627269644261636b656e642e6c65616e}
\pessHexLine{504b0102140314000000080000002100ea26ea5a400900002a2300002f0000000000000000000000a4011ae51a00757073747265616d2f504553532f4469726563744879627269644261636b656e645265736f75726365732e6c65616e504b01021403140000000800000021001f56e2f081060000a3160000280000000000000000000000a401a7ee1a00757073747265616d2f504553532f44697265637448}
\pessHexLine{79627269645265736f75726365732e6c65616e504b010214031400000008000000210033b4631525070000171c0000250000000000000000000000a4016ef51a00757073747265616d2f504553532f4469726563744879627269645365617263682e6c65616e504b010214031400000008000000210018e85bbb2a0e000023400000240000000000000000000000a401d6fc1a00757073747265616d2f504553}
\pessHexLine{532f446972656374576f726450726f6772616d2e6c65616e504b0102140314000000080000002100a41b2ab9f9070000c51e0000260000000000000000000000a401420b1b00757073747265616d2f504553532f446972656374576f726453656d616e746963732e6c65616e504b01021403140000000800000021002cb7430e920c0000f73a0000220000000000000000000000a4017f131b00757073747265}
\pessHexLine{616d2f504553532f446972656374576f726457696474682e6c65616e504b0102140314000000080000002100a4710b46400c0000c8280000200000000000000000000000a40151201b00757073747265616d2f504553532f457863657373466f75726965722e6c65616e504b0102140314000000080000002100923c8fe117050000d8110000200000000000000000000000a401cf2c1b00757073747265616d}
\pessHexLine{2f504553532f45786365737350726f66696c652e6c65616e504b010214031400000008000000210013de0f62f3050000ab1400001e0000000000000000000000a40124321b00757073747265616d2f504553532f46697865644c6f6f6b75702e6c65616e504b0102140314000000080000002100366e4ca8d1040000cd0d0000220000000000000000000000a40153381b00757073747265616d2f504553532f}
\pessHexLine{46697865644c6f6f6b75704c6f6f702e6c65616e504b0102140314000000080000002100afafcbf77a060000dc1a00002b0000000000000000000000a401643d1b00757073747265616d2f504553532f46697865644c6f6f6b7570576f7264457865637574696f6e2e6c65616e504b0102140314000000080000002100973c37afd00b000058360000290000000000000000000000a40127441b007570737472}
\pessHexLine{65616d2f504553532f46697865644c6f6f6b7570576f726450726f6772616d2e6c65616e504b0102140314000000080000002100269dbabd7f030000df0900001e0000000000000000000000a4013e501b00757073747265616d2f504553532f46697865644d656d6f72792e6c65616e504b01021403140000000800000021004021877fb3110000e94300002a0000000000000000000000a401f9531b007570}
\pessHexLine{73747265616d2f504553532f4669786564507265646963617465457865637574696f6e2e6c65616e504b01021403140000000800000021007c7898241e060000d1110000200000000000000000000000a401f4651b00757073747265616d2f504553532f466f7572696572426f756e64732e6c65616e504b01021403140000000800000021009910951d29040000d2090000240000000000000000000000a401}
\pessHexLine{506c1b00757073747265616d2f504553532f466f75726965724576616c756174696f6e2e6c65616e504b01021403140000000800000021004a06e275cd040000600e0000260000000000000000000000a401bb701b00757073747265616d2f504553532f47656f6d65747269634576616c756174696f6e2e6c65616e504b0102140314000000080000002100ca1fa41de8080000ed1d00001e00000000000000}
\pessHexLine{00000000a401cc751b00757073747265616d2f504553532f486173684d6f6d656e74732e6c65616e504b01021403140000000800000021001da209e3c70c0000f3340000250000000000000000000000a401f07e1b00757073747265616d2f504553532f48796272696442696e457865637574696f6e2e6c65616e504b0102140314000000080000002100770fd23a0f0900006e220000210000000000000000}
\pessHexLine{000000a401fa8b1b00757073747265616d2f504553532f48796272696442696e53706163652e6c65616e504b010214031400000008000000210056f5cc18510400005c0c00002b0000000000000000000000a40148951b00757073747265616d2f504553532f487962726964436c6173736963616c457865637574696f6e2e6c65616e504b01021403140000000800000021003083b8dd6c0b00007d32000022}
\pessHexLine{0000000000000000000000a401e2991b00757073747265616d2f504553532f487962726964457865637574696f6e2e6c65616e504b0102140314000000080000002100b19843247f020000e7060000230000000000000000000000a4018ea51b00757073747265616d2f504553532f48796272696453657175656e7469616c2e6c65616e504b0102140314000000080000002100e780180a210700003e1c0000}
\pessHexLine{1f0000000000000000000000a4014ea81b00757073747265616d2f504553532f496465616c53616d706c65722e6c65616e504b01021403140000000800000021002e67a5a1440600005c190000230000000000000000000000a401acaf1b00757073747265616d2f504553532f496e7465676572416c676f726974686d2e6c65616e504b0102140314000000080000002100200eb5280a060000ea1400002600}
\pessHexLine{00000000000000000000a40131b61b00757073747265616d2f504553532f496e7465676572436f72655363686564756c652e6c65616e504b01021403140000000800000021005216acaad10500003e1100002f0000000000000000000000a4017fbc1b00757073747265616d2f504553532f4b65726e656c436f6d70616374457865637574696f6e426f756e64732e6c65616e504b0102140314000000080000}
\pessHexLine{0021002ef3e4183a0c00002a2f0000250000000000000000000000a4019dc21b00757073747265616d2f504553532f4b65726e656c436f6e737472756374696f6e2e6c65616e504b0102140314000000080000002100df1c3acd3f090000791b0000270000000000000000000000a4011acf1b00757073747265616d2f504553532f4b65726e656c44656e73655265736f75726365732e6c65616e504b010214}
\pessHexLine{0314000000080000002100b9c721ec03070000ff1600001f0000000000000000000000a4019ed81b00757073747265616d2f504553532f4b65726e656c446f6d61696e2e6c65616e504b01021403140000000800000021007f34a2791f0a00002c230000200000000000000000000000a401dedf1b00757073747265616d2f504553532f4b65726e656c4c696674696e672e6c65616e504b0102140314000000}
\pessHexLine{080000002100b39def55a8060000d4170000290000000000000000000000a4013bea1b00757073747265616d2f504553532f4b65726e656c4e6174697665536d616c6c53706163652e6c65616e504b01021403140000000800000021004b47dd6b5c070000431d0000270000000000000000000000a4012af11b00757073747265616d2f504553532f4b65726e656c536d616c6c426f78426f756e64732e6c65}
\pessHexLine{616e504b01021403140000000800000021007c1e5cfed6140000eb5a0000220000000000000000000000a401cbf81b00757073747265616d2f504553532f4b65726e656c5374727563747572652e6c65616e504b01021403140000000800000021002a3284e5b712000008480000250000000000000000000000a401e10d1c00757073747265616d2f504553532f4c6976655461626c655265736f7572636573}
\pessHexLine{2e6c65616e504b01021403140000000800000021004f831892d8090000d3220000230000000000000000000000a401db201c00757073747265616d2f504553532f4c6f616465725769647468426f756e642e6c65616e504b0102140314000000080000002100345ad03fdd080000481e0000250000000000000000000000a401f42a1c00757073747265616d2f504553532f4d61696e5265736f75726365426f}
\pessHexLine{756e64732e6c65616e504b010214031400000008000000210091ff7928480500002a0d00001d0000000000000000000000a40114341c00757073747265616d2f504553532f4d6978656452616469782e6c65616e504b0102140314000000080000002100e2a6a78fa6050000af110000220000000000000000000000a40197391c00757073747265616d2f504553532f4d69786564526164697843617272792e}
\pessHexLine{6c65616e504b01021403140000000800000021003d24842e49070000bd190000250000000000000000000000a4017d3f1c00757073747265616d2f504553532f4d6f64756c6172426f785363686564756c652e6c65616e504b01021403140000000800000021000c13b35a25090000e61c0000290000000000000000000000a40109471c00757073747265616d2f504553532f4d6f64756c6172436f6d706163}
\pessHexLine{745363686564756c652e6c65616e504b01021403140000000800000021008097f54eea0a00009e2c0000270000000000000000000000a40175501c00757073747265616d2f504553532f4d6f64756c617250726f64756374536f6c7665722e6c65616e504b010214031400000008000000210076cb937afb040000b70e0000280000000000000000000000a401a45b1c00757073747265616d2f504553532f4e}
\pessHexLine{617469766542696e617279457865637574696f6e2e6c65616e504b010214031400000008000000210066be55f5f60200002b070000290000000000000000000000a401e5601c00757073747265616d2f504553532f4e617469766542696e617279506172616d65746572732e6c65616e504b01021403140000000800000021003f42bd94dd040000020f0000240000000000000000000000a40122641c007570}
\pessHexLine{73747265616d2f504553532f4e6174697665436f6d70616374436f73742e6c65616e504b010214031400000008000000210080a67c357705000038120000280000000000000000000000a40141691c00757073747265616d2f504553532f4e6174697665436f6d706163745363686564756c652e6c65616e504b010214031400000008000000210038ce3150e4080000c7210000260000000000000000000000}
\pessHexLine{a401fe6e1c00757073747265616d2f504553532f4e6174697665436f726543616e6469646174652e6c65616e504b0102140314000000080000002100887e919a5d0b0000d72a0000260000000000000000000000a40126781c00757073747265616d2f504553532f4e6174697665436f7265457865637574696f6e2e6c65616e504b0102140314000000080000002100eb34e5e2d20900000728000026000000}
\pessHexLine{0000000000000000a401c7831c00757073747265616d2f504553532f4e6174697665436f72655265736f75726365732e6c65616e504b010214031400000008000000210084aaa56759080000c8200000220000000000000000000000a401dd8d1c00757073747265616d2f504553532f4e6174697665436f726553706163652e6c65616e504b01021403140000000800000021008640d1a5f6040000270f0000}
\pessHexLine{230000000000000000000000a40176961c00757073747265616d2f504553532f4e6174697665436f72655769647468732e6c65616e504b010214031400000008000000210042ed249b890600002c1c0000280000000000000000000000a401ad9b1c00757073747265616d2f504553532f4e61746976654379636c69635265736f75726365732e6c65616e504b0102140314000000080000002100172d58e7f7}
\pessHexLine{06000032150000250000000000000000000000a4017ca21c00757073747265616d2f504553532f4e6174697665466c616754616750686173652e6c65616e504b0102140314000000080000002100de4851805e0c0000f1320000210000000000000000000000a401b6a91c00757073747265616d2f504553532f4e6174697665486164616d6172642e6c65616e504b0102140314000000080000002100e29055}
\pessHexLine{abfd010000eb040000250000000000000000000000a40153b61c00757073747265616d2f504553532f4e6174697665496e646578556e69666f726d2e6c65616e504b0102140314000000080000002100e576cb052f0a000022240000290000000000000000000000a40193b81c00757073747265616d2f504553532f4e6174697665496e7465676572457865637574696f6e2e6c65616e504b01021403140000}
\pessHexLine{00080000002100d8ca81488709000086220000270000000000000000000000a40109c31c00757073747265616d2f504553532f4e61746976654b65726e656c4272616e636865732e6c65616e504b01021403140000000800000021009da3287e9d05000020140000230000000000000000000000a401d5cc1c00757073747265616d2f504553532f4e61746976654b65726e656c446174612e6c65616e504b01}
\pessHexLine{02140314000000080000002100f07aac51980d0000a5350000240000000000000000000000a401b3d21c00757073747265616d2f504553532f4e61746976654b65726e656c44656e73652e6c65616e504b0102140314000000080000002100e402836f010800001f1d0000280000000000000000000000a4018de01c00757073747265616d2f504553532f4e61746976654b65726e656c457865637574696f6e}
\pessHexLine{2e6c65616e504b0102140314000000080000002100577d01b2eb070000831c0000280000000000000000000000a401d4e81c00757073747265616d2f504553532f4e61746976654b65726e656c5265736f75726365732e6c65616e504b010214031400000008000000210055e85c7b420800007d200000280000000000000000000000a40105f11c00757073747265616d2f504553532f4e61746976654c6f61}
\pessHexLine{646572457865637574696f6e2e6c65616e504b0102140314000000080000002100782191378004000030100000260000000000000000000000a4018df91c00757073747265616d2f504553532f4e61746976654c6f61646572496e76657273652e6c65616e504b0102140314000000080000002100d87737696b05000027140000280000000000000000000000a40151fe1c00757073747265616d2f50455353}
\pessHexLine{2f4e61746976654c6f616465725265736f75726365732e6c65616e504b0102140314000000080000002100e4b55df4a60a000029270000240000000000000000000000a40102041d00757073747265616d2f504553532f4e61746976654c6f6164657253746174652e6c65616e504b010214031400000008000000210058e4540d1a06000030130000280000000000000000000000a401ea0e1d007570737472}
\pessHexLine{65616d2f504553532f4e61746976654e756d657269635363686564756c652e6c65616e504b0102140314000000080000002100c437e6e6d1080000ff1e0000260000000000000000000000a4014a151d00757073747265616d2f504553532f4e61746976654e756d65726963536f757263652e6c65616e504b0102140314000000080000002100e26a2ba4ea0a0000eb270000220000000000000000000000a4}
\pessHexLine{015f1e1d00757073747265616d2f504553532f4e61746976655068617365476174652e6c65616e504b0102140314000000080000002100b7c59a36290d0000b1300000240000000000000000000000a40189291d00757073747265616d2f504553532f4e617469766553616d706c6572436f73742e6c65616e504b010214031400000008000000210016aa3751240c0000ad2600002500000000000000000000}
\pessHexLine{00a401f4361d00757073747265616d2f504553532f4e617469766553616d706c657253706163652e6c65616e504b010214031400000008000000210040eeef2d8a0400009f0c0000250000000000000000000000a4015b431d00757073747265616d2f504553532f4e617469766553616d706c657254726163652e6c65616e504b01021403140000000800000021004423152de8050000e01100002900000000}
\pessHexLine{00000000000000a40128481d00757073747265616d2f504553532f4e61746976655365617263685265666c656374696f6e2e6c65616e504b01021403140000000800000021006caf1641a1070000851b00002a0000000000000000000000a401574e1d00757073747265616d2f504553532f4e6174697665536d616c6c426f78457865637574696f6e2e6c65616e504b0102140314000000080000002100e8d1}
\pessHexLine{febac8060000bf150000260000000000000000000000a40140561d00757073747265616d2f504553532f4e6174697665536d616c6c426f7853706163652e6c65616e504b0102140314000000080000002100031085b46a07000070180000240000000000000000000000a4014c5d1d00757073747265616d2f504553532f4e6174697665536d616c6c4275646765742e6c65616e504b01021403140000000800}
\pessHexLine{00002100b7e28d3ca208000028200000270000000000000000000000a401f8641d00757073747265616d2f504553532f4e6174697665536d616c6c457865637574696f6e2e6c65616e504b0102140314000000080000002100a20da56c2e0b000077230000270000000000000000000000a401df6d1d00757073747265616d2f504553532f4e61746976655a65726f5265666c656374696f6e2e6c65616e504b}
\pessHexLine{01021403140000000800000021004298b0952b06000022120000260000000000000000000000a40152791d00757073747265616d2f504553532f4e6f726d616c697a656447656f6d65747269632e6c65616e504b0102140314000000080000002100f7de916142070000721a0000250000000000000000000000a401c17f1d00757073747265616d2f504553532f4e756d65726963416e676c65426f756e6473}
\pessHexLine{2e6c65616e504b0102140314000000080000002100f9200b7705080000121e0000200000000000000000000000a40146871d00757073747265616d2f504553532f4e756d65726963416e676c65732e6c65616e504b010214031400000008000000210008e858713706000081180000280000000000000000000000a401898f1d00757073747265616d2f504553532f4e756d6572696341726974686d65746963}
\pessHexLine{436f73742e6c65616e504b01021403140000000800000021003296ea6c14040000bc0b0000220000000000000000000000a40106961d00757073747265616d2f504553532f4e756d65726963436c697070696e672e6c65616e504b0102140314000000080000002100e8c334ffbe09000060220000250000000000000000000000a4015a9a1d00757073747265616d2f504553532f4e756d65726963436f6566}
\pessHexLine{66696369656e742e6c65616e504b0102140314000000080000002100ce91764f1a100000b3440000270000000000000000000000a4015ba41d00757073747265616d2f504553532f4e756d657269634f706572616e64426f756e64732e6c65616e504b01021403140000000800000021001f2a394d15080000601800001f0000000000000000000000a401bab41d00757073747265616d2f504553532f4e756d}
\pessHexLine{65726963526f6f74732e6c65616e504b0102140314000000080000002100bc3453c5d11000001d5a0000230000000000000000000000a4010cbd1d00757073747265616d2f504553532f4e756d657269635361666554726163652e6c65616e504b0102140314000000080000002100bb222c59961400003a5700002a0000000000000000000000a4011ece1d00757073747265616d2f504553532f4e756d6572}
\pessHexLine{696353616d706c65725265736f75726365732e6c65616e504b0102140314000000080000002100580dce333d0600005a120000200000000000000000000000a401fce21d00757073747265616d2f504553532f4e756d657269635365726965732e6c65616e504b01021403140000000800000021007d6ef4a181030000150a0000240000000000000000000000a40177e91d00757073747265616d2f50455353}
\pessHexLine{2f4e756d65726963537175617265526f6f742e6c65616e504b010214031400000008000000210000fed6f22d040000790c0000210000000000000000000000a4013aed1d00757073747265616d2f504553532f4e756d6572696353746f726167652e6c65616e504b010214031400000008000000210008f016bd52050000c30d0000240000000000000000000000a401a6f11d00757073747265616d2f504553}
\pessHexLine{532f5061727469616c446967697453706c69742e6c65616e504b0102140314000000080000002100a18fd267bb0b00005d2300001c0000000000000000000000a4013af71d00757073747265616d2f504553532f5072696d65486173682e6c65616e504b0102140314000000080000002100eebab87707070000c1150000200000000000000000000000a4012f031e00757073747265616d2f504553532f5072}
\pessHexLine{696d6548617368436f73742e6c65616e504b01021403140000000800000021000bbafbcee90b0000f2250000200000000000000000000000a401740a1e00757073747265616d2f504553532f5072696d65486173684c6973742e6c65616e504b010214031400000008000000210049ed135edc08000077190000210000000000000000000000a4019b161e00757073747265616d2f504553532f5072696d6548}
\pessHexLine{61736853696576652e6c65616e504b0102140314000000080000002100b086cb44ff0500007a120000270000000000000000000000a401b61f1e00757073747265616d2f504553532f50726f626162696c6973746963436f6e74726f6c2e6c65616e504b0102140314000000080000002100e63c52ec4c050000d01300002b0000000000000000000000a401fa251e00757073747265616d2f504553532f5175}
\pessHexLine{616e74756d41494741726974686d65746963436f73742e6c65616e504b0102140314000000080000002100e0b7312c3205000036120000210000000000000000000000a4018f2b1e00757073747265616d2f504553532f5175616e74756d414947436f73742e6c65616e504b010214031400000008000000210026d5b2332b070000c7240000270000000000000000000000a40100311e00757073747265616d}
\pessHexLine{2f504553532f5175616e74756d414947566563746f72436f73742e6c65616e504b0102140314000000080000002100c6af7c8e1c1500000c5b0000270000000000000000000000a40170381e00757073747265616d2f504553532f5175616e74756d416d706c696669636174696f6e2e6c65616e504b01021403140000000800000021003eb9a5d5170a000077230000260000000000000000000000a401d14d}
\pessHexLine{1e00757073747265616d2f504553532f5175616e74756d416e676c65436972637569742e6c65616e504b0102140314000000080000002100cf3efde15d0700005d150000270000000000000000000000a4012c581e00757073747265616d2f504553532f5175616e74756d416e676c65456e636f64696e672e6c65616e504b01021403140000000800000021006d375c4a6c070000df14000028000000000000}
\pessHexLine{0000000000a401ce5f1e00757073747265616d2f504553532f5175616e74756d416e676c65576f726b73706163652e6c65616e504b0102140314000000080000002100b002e356a3060000021c00002e0000000000000000000000a40180671e00757073747265616d2f504553532f5175616e74756d417070726f78696d617465457865637574696f6e2e6c65616e504b01021403140000000800000021006d}
\pessHexLine{d28373f30700004f180000260000000000000000000000a4016f6e1e00757073747265616d2f504553532f5175616e74756d436c65616e436972637569742e6c65616e504b010214031400000008000000210019d4d488b9090000cc2000002e0000000000000000000000a401a6761e00757073747265616d2f504553532f5175616e74756d436f6c6c6973696f6e436f72726563746e6573732e6c65616e50}
\pessHexLine{4b01021403140000000800000021004b4b7e935a040000280b0000270000000000000000000000a401ab801e00757073747265616d2f504553532f5175616e74756d436f6d706163744163636573732e6c65616e504b010214031400000008000000210077c46fe7790d0000b5320000280000000000000000000000a4014a851e00757073747265616d2f504553532f5175616e74756d436f6d706163745361}
\pessHexLine{6d706c65722e6c65616e504b01021403140000000800000021005cb8f5aa9b050000281100001f0000000000000000000000a40109931e00757073747265616d2f504553532f5175616e74756d4572726f722e6c65616e504b01021403140000000800000021001f1dc1487714000071550000290000000000000000000000a401e1981e00757073747265616d2f504553532f5175616e74756d457863657373}
\pessHexLine{457865637574696f6e2e6c65616e504b01021403140000000800000021001a37b10947070000a31700002c0000000000000000000000a4019fad1e00757073747265616d2f504553532f5175616e74756d466f75726965724d6561737572656d656e742e6c65616e504b0102140314000000080000002100d5430cee2c0c0000f12e0000220000000000000000000000a40130b51e00757073747265616d2f50}
\pessHexLine{4553532f5175616e74756d486164616d6172642e6c65616e504b0102140314000000080000002100f647a6a59607000068190000250000000000000000000000a4019cc11e00757073747265616d2f504553532f5175616e74756d4c6f616465724572726f722e6c65616e504b01021403140000000800000021006ad1c1266c0a0000602500002b0000000000000000000000a40175c91e0075707374726561}
\pessHexLine{6d2f504553532f5175616e74756d4d65617375726564436f6c6c6973696f6e2e6c65616e504b0102140314000000080000002100174f99048e060000b61300002a0000000000000000000000a4012ad41e00757073747265616d2f504553532f5175616e74756d4d6561737572656d656e744572726f722e6c65616e504b01021403140000000800000021002c5964fab80300009b0900002b00000000000000}
\pessHexLine{00000000a40100db1e00757073747265616d2f504553532f5175616e74756d4e61746976654d6561737572656d656e742e6c65616e504b0102140314000000080000002100f7df57eba0060000e1120000230000000000000000000000a40101df1e00757073747265616d2f504553532f5175616e74756d4e61746976655146542e6c65616e504b0102140314000000080000002100f09fca893f0e0000c82e}
\pessHexLine{0000250000000000000000000000a401e2e51e00757073747265616d2f504553532f5175616e74756d4e617469766553686966742e6c65616e504b0102140314000000080000002100aa5be3060c060000cb1300002c0000000000000000000000a40164f41e00757073747265616d2f504553532f5175616e74756d4e756d65726963426f785363686564756c652e6c65616e504b0102140314000000080000}
\pessHexLine{00210045749e19dd08000065190000280000000000000000000000a401bafa1e00757073747265616d2f504553532f5175616e74756d4e756d65726963436f6d706163742e6c65616e504b01021403140000000800000021000c481ce5ad0600005c150000270000000000000000000000a401dd031f00757073747265616d2f504553532f5175616e74756d4e756d657269634c6f616465722e6c65616e504b}
\pessHexLine{010214031400000008000000210078b9c6e6a9090000be210000280000000000000000000000a401cf0a1f00757073747265616d2f504553532f5175616e74756d4e756d6572696353616d706c65722e6c65616e504b010214031400000008000000210048e5f2395a080000dd190000290000000000000000000000a401be141f00757073747265616d2f504553532f5175616e74756d4e756d657269635363}
\pessHexLine{686564756c652e6c65616e504b0102140314000000080000002100e1826fa294070000bc190000270000000000000000000000a4015f1d1f00757073747265616d2f504553532f5175616e74756d4e756d65726963536f757263652e6c65616e504b0102140314000000080000002100cf0084f26611000059490000290000000000000000000000a40138251f00757073747265616d2f504553532f5175616e}
\pessHexLine{74756d506164646564457865637574696f6e2e6c65616e504b0102140314000000080000002100df23a82fd70e000046330000250000000000000000000000a401e5361f00757073747265616d2f504553532f5175616e74756d5068617365426f756e64732e6c65616e504b01021403140000000800000021006a0324ac730a00004d260000250000000000000000000000a401ff451f00757073747265616d}
\pessHexLine{2f504553532f5175616e74756d5072657061726174696f6e2e6c65616e504b0102140314000000080000002100a2170fd8cf070000e61c00001d0000000000000000000000a401b5501f00757073747265616d2f504553532f5175616e74756d5146542e6c65616e504b010214031400000008000000210022e3a8e0b70800009c1e00002f0000000000000000000000a401bf581f00757073747265616d2f50}
\pessHexLine{4553532f5175616e74756d526f746174696f6e4465636f6d706f736974696f6e2e6c65616e504b010214031400000008000000210067dcf9ddf00a0000f32c00002b0000000000000000000000a401c3611f00757073747265616d2f504553532f5175616e74756d526f746174696f6e457865637574696f6e2e6c65616e504b0102140314000000080000002100c3ffb58a490b000000240000260000000000}
\pessHexLine{000000000000a401fc6c1f00757073747265616d2f504553532f5175616e74756d5368696674436972637569742e6c65616e504b0102140314000000080000002100d0856c83910800007b1b0000270000000000000000000000a40189781f00757073747265616d2f504553532f5175616e74756d536f75726365436972637569742e6c65616e504b0102140314000000080000002100e973e313e604000027}
\pessHexLine{0f0000250000000000000000000000a4015f811f00757073747265616d2f504553532f5175616e74756d53746174654d65747269632e6c65616e504b01021403140000000800000021000dfaebd8260a0000cc1d0000270000000000000000000000a40188861f00757073747265616d2f504553532f5175616e74756d556e69666f726d536f6c7665722e6c65616e504b0102140314000000080000002100b0}
\pessHexLine{f440cf22060000bf1400002a0000000000000000000000a401f3901f00757073747265616d2f504553532f52616e6b5265636f76657279576f726450726f6772616d2e6c65616e504b0102140314000000080000002100bb95fc3e57070000071a00001d0000000000000000000000a4015d971f00757073747265616d2f504553532f52616e6b57696e646f772e6c65616e504b010214031400000008000000}
\pessHexLine{2100759fa3e1070300004a080000280000000000000000000000a401ef9e1f00757073747265616d2f504553532f52616e6b65644879627269645472616e73706f72742e6c65616e504b01021403140000000800000021005720e956580500008e100000220000000000000000000000a4013ca21f00757073747265616d2f504553532f526174696f6e616c436f6d706c65782e6c65616e504b010214031400}
\pessHexLine{0000080000002100cfbe77adfe0e000029610000220000000000000000000000a401d4a71f00757073747265616d2f504553532f526177416e676c6550726f6772616d2e6c65616e504b01021403140000000800000021004ddea57df6050000b0160000260000000000000000000000a40112b71f00757073747265616d2f504553532f52617743686172616374657250726f6772616d2e6c65616e504b0102}
\pessHexLine{140314000000080000002100f551a5244f070000271a0000250000000000000000000000a4014cbd1f00757073747265616d2f504553532f526177436f656666696369656e74436f73742e6c65616e504b010214031400000008000000210016467799680f0000c0460000280000000000000000000000a401dec41f00757073747265616d2f504553532f526177436f656666696369656e7450726f6772616d}
\pessHexLine{2e6c65616e504b0102140314000000080000002100163c3ba6e40800000a2c0000260000000000000000000000a4018cd41f00757073747265616d2f504553532f52617747656f6d657472696350726f6772616d2e6c65616e504b010214031400000008000000210044110d68130800007f210000230000000000000000000000a401b4dd1f00757073747265616d2f504553532f5261774c6f616465725072}
\pessHexLine{6f6772616d2e6c65616e504b0102140314000000080000002100b12d1b86140400001f0f0000250000000000000000000000a40108e61f00757073747265616d2f504553532f5261774c6f616465725361666554726163652e6c65616e504b010214031400000008000000210089529a89f8070000b92000001d0000000000000000000000a4015fea1f00757073747265616d2f504553532f5261774e756d65}
\pessHexLine{7269632e6c65616e504b01021403140000000800000021006c6aea61f8060000001d0000230000000000000000000000a40192f21f00757073747265616d2f504553532f5261774e756d65726963416e676c65732e6c65616e504b0102140314000000080000002100352a305e9d0a0000862e0000230000000000000000000000a401cbf91f00757073747265616d2f504553532f5261774e756d6572696342}
\pessHexLine{6f756e64732e6c65616e504b0102140314000000080000002100a2a03a3e9d0700003d1c0000280000000000000000000000a401a9042000757073747265616d2f504553532f5261774e756d65726963436f656666696369656e742e6c65616e504b01021403140000000800000021005d8ccf775d0800001a300000240000000000000000000000a4018c0c2000757073747265616d2f504553532f5261774e}
\pessHexLine{756d6572696350726f6772616d2e6c65616e504b0102140314000000080000002100dc1b933f360600004f1300001d0000000000000000000000a4012b152000757073747265616d2f504553532f52617750726f6772616d2e6c65616e504b0102140314000000080000002100adcd5ffc9a0c0000942d0000220000000000000000000000a4019c1b2000757073747265616d2f504553532f526177576f7264}
\pessHexLine{4c6f776572696e672e6c65616e504b0102140314000000080000002100c44768e118050000390f0000200000000000000000000000a40176282000757073747265616d2f504553532f526177576f72644e61746976652e6c65616e504b0102140314000000080000002100cc162c40f1010000de040000230000000000000000000000a401cc2d2000757073747265616d2f504553532f5265736f7572636545}
\pessHexLine{6e76656c6f70652e6c65616e504b0102140314000000080000002100f07f124019090000281e0000230000000000000000000000a401fe2f2000757073747265616d2f504553532f526f756e64656447656f6d65747269632e6c65616e504b0102140314000000080000002100b53b0ded4f0400002b0c0000210000000000000000000000a40158392000757073747265616d2f504553532f53616d706c6550}
\pessHexLine{6172746e6572732e6c65616e504b0102140314000000080000002100a3a8b018b20700000c1d00001f0000000000000000000000a401e63d2000757073747265616d2f504553532f5365617263684275646765742e6c65616e504b01021403140000000800000021004762fecab20d0000a9320000220000000000000000000000a401d5452000757073747265616d2f504553532f5365617263684578656375}
\pessHexLine{74696f6e2e6c65616e504b01021403140000000800000021003730065d35080000281a0000200000000000000000000000a401c7532000757073747265616d2f504553532f5365617263685265696e6465782e6c65616e504b0102140314000000080000002100c5b454d789050000dc0f00001e0000000000000000000000a4013a5c2000757073747265616d2f504553532f53656172636854726163652e6c}
\pessHexLine{65616e504b010214031400000008000000210057202cc19e0200005f060000240000000000000000000000a401ff612000757073747265616d2f504553532f53657175656e7469616c506169724c61772e6c65616e504b01021403140000000800000021001a71127724070000531900002a0000000000000000000000a401df642000757073747265616d2f504553532f5369676e6564426974436f6f726469}
\pessHexLine{6e617465576f72642e6c65616e504b010214031400000008000000210060a438ed1607000088190000270000000000000000000000a4014b6c2000757073747265616d2f504553532f5369676e65644b6579576f726450726f6772616d2e6c65616e504b010214031400000008000000210060358e72af0700003c1900001d0000000000000000000000a401a6732000757073747265616d2f504553532f5369}
\pessHexLine{676e6564576f72642e6c65616e504b0102140314000000080000002100bdfd610aa305000008160000240000000000000000000000a401907b2000757073747265616d2f504553532f5369676e6564576f726450726f6772616d2e6c65616e504b0102140314000000080000002100b032e8546d050000411200001b0000000000000000000000a40175812000757073747265616d2f504553532f536f727443}
\pessHexLine{6f73742e6c65616e504b0102140314000000080000002100cfa395b0730700003a180000230000000000000000000000a4011b872000757073747265616d2f504553532f536f7274656444696374696f6e6172792e6c65616e504b0102140314000000080000002100051d96225b08000001190000280000000000000000000000a401cf8e2000757073747265616d2f504553532f53746162696c6974794272}
\pessHexLine{616e63684275646765742e6c65616e504b01021403140000000800000021005456426815060000ff140000240000000000000000000000a40170972000757073747265616d2f504553532f53746162696c69747944697370617463682e6c65616e504b010214031400000008000000210042bceb8f5e150000a25c0000230000000000000000000000a401c79d2000757073747265616d2f504553532f537461}
\pessHexLine{62696c697479466f75726965722e6c65616e504b0102140314000000080000002100ed8d9ff41710000083440000240000000000000000000000a40166b32000757073747265616d2f504553532f53746162696c6974794f72646572696e672e6c65616e504b010214031400000008000000210040e793fd450800001c1a0000230000000000000000000000a401bfc32000757073747265616d2f504553532f}
\pessHexLine{53746162696c6974795065656c696e672e6c65616e504b0102140314000000080000002100a23b254d8a080000861d0000230000000000000000000000a40145cc2000757073747265616d2f504553532f53746162696c69747950726f66696c652e6c65616e504b010214031400000008000000210011682e297b070000e01c0000260000000000000000000000a40110d52000757073747265616d2f504553}
\pessHexLine{532f53746162696c697479526564756374696f6e732e6c65616e504b010214031400000008000000210066e9aebb28080000491e0000210000000000000000000000a401cfdc2000757073747265616d2f504553532f5461626c65576f726450686173652e6c65616e504b01021403140000000800000021008e402ce56f050000d81900002a0000000000000000000000a40136e52000757073747265616d2f}
\pessHexLine{504553532f5461626c65576f726450686173655265736f75726365732e6c65616e504b0102140314000000080000002100a9690e4fdf0b00008b2a0000230000000000000000000000a401edea2000757073747265616d2f504553532f5461626c65576f726450726f6772616d2e6c65616e504b0102140314000000080000002100fe941d7cae0a00008c250000230000000000000000000000a4010df72000}
\pessHexLine{757073747265616d2f504553532f5461626c65576f72645175616e74756d2e6c65616e504b0102140314000000080000002100ab3035fc740c0000bc3200002a0000000000000000000000a401fc012100757073747265616d2f504553532f5461626c65576f72645175616e74756d436f6d707574652e6c65616e504b0102140314000000080000002100a257d4b4360800001d2300002c0000000000000000}
\pessHexLine{000000a401b80e2100757073747265616d2f504553532f5461626c65576f72645175616e74756d5265736f75726365732e6c65616e504b01021403140000000800000021007c087fdc3306000039150000220000000000000000000000a40138172100757073747265616d2f504553532f5461626c65576f72645365617263682e6c65616e504b0102140314000000080000002100df1a169b070a00008e2200}
\pessHexLine{00260000000000000000000000a401ab1d2100757073747265616d2f504553532f556e72616e6b576f7264457865637574696f6e2e6c65616e504b01021403140000000800000021005f41e714b00800003a1f0000250000000000000000000000a401f6272100757073747265616d2f504553532f556e72616e6b576f726446696e69736865642e6c65616e504b01021403140000000800000021001abf6a48}
\pessHexLine{1709000012260000240000000000000000000000a401e9302100757073747265616d2f504553532f556e72616e6b576f726450726f6772616d2e6c65616e504b01021403140000000800000021007c55a3da7c040000a70c0000270000000000000000000000a401423a2100757073747265616d2f504553532f576f726441726974686d657469634e61746976652e6c65616e504b0102140314000000080000}
\pessHexLine{0021005ba201c5d509000022220000280000000000000000000000a401033f2100757073747265616d2f504553532f576f726441726974686d6574696350726f6772616d2e6c65616e504b01021403140000000800000021004c6f41c4860d000069310000280000000000000000000000a4011e492100757073747265616d2f504553532f576f726441726974686d657469635175616e74756d2e6c65616e50}
\pessHexLine{4b0102140314000000080000002100c579044fa80900008d200000240000000000000000000000a401ea562100757073747265616d2f504553532f576f726441726974686d657469635353412e6c65616e504b0102140314000000080000002100b23458ece206000083170000370000000000000000000000a401d4602100757073747265616d2f5175616e74756d416c672f436f6d706f6e656e74732f4269}
\pessHexLine{6e6172794c6162656c456e636f64696e672e6c65616e504b0102140314000000080000002100c5b576862c090000982a00003a0000000000000000000000a4010b682100757073747265616d2f5175616e74756d416c672f436f6d706f6e656e74732f456e636f6465642f42697447617465732f42617369632e6c65616e504b010214031400000008000000210045338dc59e08000017340000480000000000}
\pessHexLine{000000000000a4018f712100757073747265616d2f5175616e74756d416c672f436f6d706f6e656e74732f456e636f6465642f42697447617465732f42696e6172794c6162656c456e636f64696e672e6c65616e504b010214031400000008000000210059f3728c9f090000f9290000480000000000000000000000a401937a2100757073747265616d2f5175616e74756d416c672f436f6d706f6e656e7473}
\pessHexLine{2f456e636f6465642f42697447617465732f436f6e74726f6c6c65642f426f72726f7765642e6c65616e504b01021403140000000800000021007269fde31e070000701e0000470000000000000000000000a40198842100757073747265616d2f5175616e74756d416c672f436f6d706f6e656e74732f456e636f6465642f42697447617465732f436f6e74726f6c6c65642f50726f647563742e6c65616e50}
\pessHexLine{4b0102140314000000080000002100ac020aa590060000a9180000450000000000000000000000a4011b8c2100757073747265616d2f5175616e74756d416c672f436f6d706f6e656e74732f456e636f6465642f42697447617465732f436f6e74726f6c6c65642f536d616c6c2e6c65616e504b01021403140000000800000021001bb95a6e590e000014510000420000000000000000000000a4010e932100}
\pessHexLine{757073747265616d2f5175616e74756d416c672f436f6d706f6e656e74732f456e636f6465642f42697447617465732f44697274792f436f6e74726f6c2e6c65616e504b010214031400000008000000210058755b660b0400001b0a0000440000000000000000000000a401c7a12100757073747265616d2f5175616e74756d416c672f436f6d706f6e656e74732f456e636f6465642f42697447617465732f}
\pessHexLine{44697274792f5072656469636174652e6c65616e504b0102140314000000080000002100e4667dfd9208000059220000420000000000000000000000a40134a62100757073747265616d2f5175616e74756d416c672f436f6d706f6e656e74732f456e636f6465642f42697447617465732f46756c6c506c6163656d656e742e6c65616e504b01021403140000000800000021006796a61961080000101c0000}
\pessHexLine{480000000000000000000000a40126af2100757073747265616d2f5175616e74756d416c672f436f6d706f6e656e74732f456e636f6465642f42697447617465732f46756c6c506c6163656d656e742f47617465732e6c65616e504b0102140314000000080000002100e0425496a221000062dc00003d0000000000000000000000a401edb72100757073747265616d2f5175616e74756d416c672f436f6d70}
\pessHexLine{6f6e656e74732f456e636f6465642f42697447617465732f47617465537065632e6c65616e504b010214031400000008000000210001b667fefe14000002990000430000000000000000000000a401ead92100757073747265616d2f5175616e74756d416c672f436f6d706f6e656e74732f456e636f6465642f42697447617465732f51756269745072696d69746976652e6c65616e504b0102140314000000}
\pessHexLine{0800000021000b2d8037850b0000504b0000400000000000000000000000a40149ef2100757073747265616d2f5175616e74756d416c672f436f6d706f6e656e74732f456e636f6465642f42697447617465732f5265616c697a6174696f6e2e6c65616e504b010214031400000008000000210038118bc3f70300008f0a00003e0000000000000000000000a4012cfb2100757073747265616d2f5175616e74}
\pessHexLine{756d416c672f436f6d706f6e656e74732f456e636f6465642f42697447617465732f5265736f75726365732e6c65616e504b01021403140000000800000021008f0262707608000017380000390000000000000000000000a4017fff2100757073747265616d2f5175616e74756d416c672f436f6d706f6e656e74732f456e636f6465642f42697447617465732f537761702e6c65616e504b01021403140000}
\pessHexLine{00080000002100faf8ee18f80800003e250000420000000000000000000000a4014c082200757073747265616d2f5175616e74756d416c672f436f6d706f6e656e74732f456e636f6465642f42697447617465732f57697265506c6163656d656e742e6c65616e504b01021403140000000800000021004cfe861afb1f00002d210100450000000000000000000000a401a4112200757073747265616d2f5175}
\pessHexLine{616e74756d416c672f436f6d706f6e656e74732f456e636f6465642f42697447617465732f576f72642f436f6e7374616e74586f722e6c65616e504b0102140314000000080000002100e9449e9cbc0a0000bf5d0000490000000000000000000000a40102322200757073747265616d2f5175616e74756d416c672f436f6d706f6e656e74732f456e636f6465642f42697447617465732f576f72642f436f6e}
\pessHexLine{74726f6c6c65642f537761702e6c65616e504b0102140314000000080000002100d64b0c79260d0000d65e0000480000000000000000000000a401253d2200757073747265616d2f5175616e74756d416c672f436f6d706f6e656e74732f456e636f6465642f42697447617465732f576f72642f436f6e74726f6c6c65642f586f722e6c65616e504b010214031400000008000000210001d8d5627b16000082}
\pessHexLine{b60000450000000000000000000000a401b14a2200757073747265616d2f5175616e74756d416c672f436f6d706f6e656e74732f456e636f6465642f42697447617465732f576f72642f4379636c696353686966742e6c65616e504b0102140314000000080000002100190d5b7ed5050000d40f00004b0000000000000000000000a4018f612200757073747265616d2f5175616e74756d416c672f436f6d70}
\pessHexLine{6f6e656e74732f456e636f6465642f42697447617465732f576f72642f44697274792f436f6e6a756e6374696f6e2e6c65616e504b01021403140000000800000021003850e7cfd6070000c7180000580000000000000000000000a401cd672200757073747265616d2f5175616e74756d416c672f436f6d706f6e656e74732f456e636f6465642f42697447617465732f576f72642f44697274792f436f6e6a}
\pessHexLine{756e6374696f6e2f43616e63656c6c6174696f6e2e6c65616e504b01021403140000000800000021004102fdbb56070000ff170000530000000000000000000000a40119702200757073747265616d2f5175616e74756d416c672f436f6d706f6e656e74732f456e636f6465642f42697447617465732f576f72642f44697274792f436f6e6a756e6374696f6e2f50726f6772616d2e6c65616e504b01021403}
\pessHexLine{14000000080000002100973483c07c060000be120000480000000000000000000000a401e0772200757073747265616d2f5175616e74756d416c672f436f6d706f6e656e74732f456e636f6465642f42697447617465732f576f72642f44697274792f5a65726f546573742e6c65616e504b0102140314000000080000002100df09ac87c5080000542300004e0000000000000000000000a401c27e22007570}
\pessHexLine{73747265616d2f5175616e74756d416c672f436f6d706f6e656e74732f456e636f6465642f42697447617465732f576f72642f4f6e6544697274792f436f6e6a756e6374696f6e2e6c65616e504b0102140314000000080000002100d4cba86186060000ee130000490000000000000000000000a401f3872200757073747265616d2f5175616e74756d416c672f436f6d706f6e656e74732f456e636f646564}
\pessHexLine{2f42697447617465732f576f72642f4f6e6544697274792f4c61796f75742e6c65616e504b010214031400000008000000210000f927a4e0070000cf1900004f0000000000000000000000a401e08e2200757073747265616d2f5175616e74756d416c672f436f6d706f6e656e74732f456e636f6465642f42697447617465732f576f72642f4f6e6544697274792f4d756c7469436f6e74726f6c2e6c65616e}
\pessHexLine{504b01021403140000000800000021001bcc000c54080000401d00004c0000000000000000000000a4012d972200757073747265616d2f5175616e74756d416c672f436f6d706f6e656e74732f456e636f6465642f42697447617465732f576f72642f4f6e6544697274792f5265736f75726365732e6c65616e504b010214031400000008000000210094a21a1146070000aa1d00004d000000000000000000}
\pessHexLine{0000a401eb9f2200757073747265616d2f5175616e74756d416c672f436f6d706f6e656e74732f456e636f6465642f42697447617465732f576f72642f4f6e6544697274792f5375624c61796f7574732e6c65616e504b01021403140000000800000021002c59c125590b00008d3000003d0000000000000000000000a4019ca72200757073747265616d2f5175616e74756d416c672f436f6d706f6e656e74}
\pessHexLine{732f456e636f6465642f42697447617465732f576f72642f586f722e6c65616e504b0102140314000000080000002100ef1c6d25db20000050a50000420000000000000000000000a40150b32200757073747265616d2f5175616e74756d416c672f436f6d706f6e656e74732f456e636f6465642f42697447617465732f576f72642f5a65726f546573742e6c65616e504b0102140314000000080000002100}
\pessHexLine{7d31b53b4f0a000040260000330000000000000000000000a4018bd42200757073747265616d2f5175616e74756d416c672f436f6d706f6e656e74732f456e636f6465642f436972637569742e6c65616e504b010214031400000008000000210078bd90622f040000030c0000370000000000000000000000a4012bdf2200757073747265616d2f5175616e74756d416c672f436f6d706f6e656e74732f4761}
\pessHexLine{74654d6f64656c2f416c676f726974686d2e6c65616e504b0102140314000000080000002100f9a9e0026e060000451900003f0000000000000000000000a401afe32200757073747265616d2f5175616e74756d416c672f436f6d706f6e656e74732f476174654d6f64656c2f416c676f726974686d2f41646a6f696e742e6c65616e504b01021403140000000800000021000347c36d480400006a0d000049}
\pessHexLine{0000000000000000000000a4017aea2200757073747265616d2f5175616e74756d416c672f436f6d706f6e656e74732f476174654d6f64656c2f416c676f726974686d2f41646a6f696e742f5265736f75726365732e6c65616e504b0102140314000000080000002100341f34f28505000087130000430000000000000000000000a40129ef2200757073747265616d2f5175616e74756d416c672f436f6d70}
\pessHexLine{6f6e656e74732f476174654d6f64656c2f416c676f726974686d2f5065726d75746174696f6e2e6c65616e504b01021403140000000800000021000770fbcfa003000084090000350000000000000000000000a4010ff52200757073747265616d2f5175616e74756d416c672f436f6d706f6e656e74732f476174654d6f64656c2f466f75726965722e6c65616e504b01021403140000000800000021003e51}
\pessHexLine{f6d2820500003d180000360000000000000000000000a40102f92200757073747265616d2f5175616e74756d416c672f436f6d706f6e656e74732f47617465732f436f6e737472756374696f6e2e6c65616e504b0102140314000000080000002100443dc0574c040000170c0000460000000000000000000000a401d8fe2200757073747265616d2f5175616e74756d416c672f436f6d706f6e656e74732f47}
\pessHexLine{617465732f436f6e74726f6c6c656450686173652f436f6e737472756374696f6e2e6c65616e504b0102140314000000080000002100cf66c3f44a040000290e0000450000000000000000000000a40188032300757073747265616d2f5175616e74756d416c672f436f6d706f6e656e74732f47617465732f436f6e74726f6c6c656450686173652f436f6f7264696e617465732e6c65616e504b0102140314}
\pessHexLine{000000080000002100e8f0af14dc030000790a0000420000000000000000000000a40135082300757073747265616d2f5175616e74756d416c672f436f6d706f6e656e74732f47617465732f436f6e74726f6c6c656450686173652f4f70657261746f722e6c65616e504b0102140314000000080000002100f1de37a8e60400008a0f0000420000000000000000000000a401710c2300757073747265616d2f}
\pessHexLine{5175616e74756d416c672f436f6d706f6e656e74732f47617465732f436f6e74726f6c6c656450686173652f506879736963616c2e6c65616e504b01021403140000000800000021008528458f2c040000620b0000430000000000000000000000a401b7112300757073747265616d2f5175616e74756d416c672f436f6d706f6e656e74732f47617465732f436f6e74726f6c6c656450686173652f506c6163}
\pessHexLine{656d656e742e6c65616e504b0102140314000000080000002100565d01710005000008100000470000000000000000000000a40144162300757073747265616d2f5175616e74756d416c672f436f6d706f6e656e74732f47617465732f436f6e74726f6c6c656450686173652f517562697452656769737465722e6c65616e504b01021403140000000800000021008ceb42b9270700001e1800004300000000}
\pessHexLine{00000000000000a401a91b2300757073747265616d2f5175616e74756d416c672f436f6d706f6e656e74732f47617465732f436f6e74726f6c6c656450686173652f53656d616e746963732e6c65616e504b0102140314000000080000002100d1dd390550070000ba190000320000000000000000000000a40131232300757073747265616d2f5175616e74756d416c672f436f6d706f6e656e74732f476174}
\pessHexLine{65732f4f70657261746f722e6c65616e504b010214031400000008000000210089faab3721030000e9080000370000000000000000000000a401d12a2300757073747265616d2f5175616e74756d416c672f436f6d706f6e656e74732f47617465732f50686173654f70657261746f722e6c65616e504b01021403140000000800000021003427fd71ad030000f10a00003d0000000000000000000000a40147}
\pessHexLine{2e2300757073747265616d2f5175616e74756d416c672f436f6d706f6e656e74732f47617465732f53696e676c6551756269742f456e74726965732e6c65616e504b0102140314000000080000002100638890bdc30700005f1800002e0000000000000000000000a4014f322300757073747265616d2f5175616e74756d416c672f436f6d706f6e656e74732f47617465732f537761702e6c65616e504b0102}
\pessHexLine{140314000000080000002100d7ca7bf85a050000b01400003a0000000000000000000000a4015e3a2300757073747265616d2f5175616e74756d416c672f436f6d706f6e656e74732f47617465732f537761702f436f6f7264696e617465732e6c65616e504b01021403140000000800000021005c23d0a7b2030000ec0f0000340000000000000000000000a40110402300757073747265616d2f5175616e74}
\pessHexLine{756d416c672f436f6d706f6e656e74732f47617465732f537761702f4c6162656c2e6c65616e504b0102140314000000080000002100f6dfa9450002000001040000370000000000000000000000a40114442300757073747265616d2f5175616e74756d416c672f436f6d706f6e656e74732f47617465732f537761702f4f70657261746f722e6c65616e504b01021403140000000800000021001f90bf2ba7}
\pessHexLine{040000810d0000370000000000000000000000a40169462300757073747265616d2f5175616e74756d416c672f436f6d706f6e656e74732f47617465732f537761702f506879736963616c2e6c65616e504b0102140314000000080000002100c79fbc7d24080000881c00003c0000000000000000000000a401654b2300757073747265616d2f5175616e74756d416c672f436f6d706f6e656e74732f476174}
\pessHexLine{65732f537761702f517562697452656769737465722e6c65616e504b01021403140000000800000021003ebcd16b10070000e61a0000280000000000000000000000a401e3532300757073747265616d2f5175616e74756d416c672f436f6d706f6e656e74732f4b6574732e6c65616e504b0102140314000000080000002100041bb9bfd80600006f1c0000320000000000000000000000a401395b23007570}
\pessHexLine{73747265616d2f5175616e74756d416c672f436f6d706f6e656e74732f51756269745072696d69746976652e6c65616e504b0102140314000000080000002100b8c2a37b7f020000440500003a0000000000000000000000a40161622300757073747265616d2f5175616e74756d416c672f436f6d706f6e656e74732f51756269745072696d69746976652f41646a6f696e742e6c65616e504b010214031400}
\pessHexLine{000008000000210011a304df6205000078150000380000000000000000000000a40138652300757073747265616d2f5175616e74756d416c672f436f6d706f6e656e74732f51756269745072696d69746976652f42617369732e6c65616e504b0102140314000000080000002100ff738a64f0050000e61300003b0000000000000000000000a401f06a2300757073747265616d2f5175616e74756d416c672f}
\pessHexLine{436f6d706f6e656e74732f51756269745072696d69746976652f4f70657261746f722e6c65616e504b0102140314000000080000002100a44b1fc38f040000210e00003c0000000000000000000000a40139712300757073747265616d2f5175616e74756d416c672f436f6d706f6e656e74732f51756269745072696d69746976652f506c6163656d656e742e6c65616e504b01021403140000000800000021}
\pessHexLine{00504a968a00040000320f00003c0000000000000000000000a40122762300757073747265616d2f5175616e74756d416c672f436f6d706f6e656e74732f51756269745072696d69746976652f53656d616e746963732e6c65616e504b01021403140000000800000021005c93e789830600008f190000370000000000000000000000a4017c7a2300757073747265616d2f5175616e74756d416c672f436f6d}
\pessHexLine{706f6e656e74732f51756269745072696d69746976652f576f72642e6c65616e504b010214031400000008000000210065f418c98406000097180000330000000000000000000000a40154812300757073747265616d2f5175616e74756d416c672f436f72652f426173652f4163636f756e74696e672f4576656e742e6c65616e504b010214031400000008000000210017d4ea026a08000038180000320000}
\pessHexLine{000000000000000000a40129882300757073747265616d2f5175616e74756d416c672f436f72652f426173652f4163636f756e74696e672f4b696e642e6c65616e504b0102140314000000080000002100ff11dc10990e0000b24200003a0000000000000000000000a401e3902300757073747265616d2f5175616e74756d416c672f436f72652f426173652f4163636f756e74696e672f5265736f75726365}
\pessHexLine{506f6f6c2e6c65616e504b0102140314000000080000002100c20350ed55080000561b0000330000000000000000000000a401d49f2300757073747265616d2f5175616e74756d416c672f436f72652f426173652f4163636f756e74696e672f53686170652e6c65616e504b0102140314000000080000002100c5f10dab75040000070c0000320000000000000000000000a4017aa82300757073747265616d}
\pessHexLine{2f5175616e74756d416c672f436f72652f426173652f436c6173736963616c2f4d6f64656c2e6c65616e504b01021403140000000800000021007a2c669edd060000d9190000330000000000000000000000a4013fad2300757073747265616d2f5175616e74756d416c672f436f72652f426173652f436c6173736963616c2f4f7261636c652e6c65616e504b01021403140000000800000021003a247b5086}
\pessHexLine{0300008d0800003d0000000000000000000000a4016db42300757073747265616d2f5175616e74756d416c672f436f72652f426173652f436c6173736963616c2f4f7261636c652f5369676e61747572652e6c65616e504b010214031400000008000000210021a11a839b030000a6080000320000000000000000000000a4014eb82300757073747265616d2f5175616e74756d416c672f436f72652f426173}
\pessHexLine{652f436c6173736963616c2f56616c75652e6c65616e504b0102140314000000080000002100b8e44d62f40500001b170000330000000000000000000000a40139bc2300757073747265616d2f5175616e74756d416c672f436f72652f426173652f436f6e74726f6c2f4f70657261746f722e6c65616e504b01021403140000000800000021008188f9e5230300002d070000330000000000000000000000a4}
\pessHexLine{017ec22300757073747265616d2f5175616e74756d416c672f436f72652f426173652f44657074682f4576656e74436f756e742e6c65616e504b01021403140000000800000021003120c64cc10d0000c93000002d0000000000000000000000a401f2c52300757073747265616d2f5175616e74756d416c672f436f72652f426173652f44657074682f457870722e6c65616e504b0102140314000000080000}
\pessHexLine{002100414bf017d1050000af1400002d0000000000000000000000a401fed32300757073747265616d2f5175616e74756d416c672f436f72652f426173652f476174652f42617369632e6c65616e504b01021403140000000800000021006f652c37760500000f0f00002d0000000000000000000000a4011ada2300757073747265616d2f5175616e74756d416c672f436f72652f426173652f476174652f4d}
\pessHexLine{6f64656c2e6c65616e504b01021403140000000800000021006e2b9ae1e20900007e240000340000000000000000000000a401dbdf2300757073747265616d2f5175616e74756d416c672f436f72652f426173652f476174652f4f70657261746f724e6f726d2e6c65616e504b01021403140000000800000021008ffaec65a10400003a0e0000310000000000000000000000a4010fea230075707374726561}
\pessHexLine{6d2f5175616e74756d416c672f436f72652f426173652f476174652f506c6163656d656e742e6c65616e504b01021403140000000800000021009110e9b9bd020000900600003b0000000000000000000000a401ffee2300757073747265616d2f5175616e74756d416c672f436f72652f426173652f476174652f506c6163656d656e742f43616e6f6e6963616c2e6c65616e504b0102140314000000080000}
\pessHexLine{0021005718c45741030000c20900003e0000000000000000000000a40115f22300757073747265616d2f5175616e74756d416c672f436f72652f426173652f476174652f506c6163656d656e742f436f6e737472756374696f6e2e6c65616e504b0102140314000000080000002100b8b0e0b96c030000670800003a0000000000000000000000a401b2f52300757073747265616d2f5175616e74756d416c67}
\pessHexLine{2f436f72652f426173652f476174652f506c6163656d656e742f446961676f6e616c2e6c65616e504b0102140314000000080000002100a899ca98080500000b1000003d0000000000000000000000a40176f92300757073747265616d2f5175616e74756d416c672f436f72652f426173652f476174652f506c6163656d656e742f5065726d75746174696f6e2e6c65616e504b010214031400000008000000}
\pessHexLine{2100665ad6ff74080000a71e00002f0000000000000000000000a401d9fe2300757073747265616d2f5175616e74756d416c672f436f72652f426173652f476174652f556e69746172792e6c65616e504b010214031400000008000000210029ee51aba1020000fe050000370000000000000000000000a4019a072400757073747265616d2f5175616e74756d416c672f436f72652f426173652f476174652f}
\pessHexLine{556e69746172792f41646a6f696e742e6c65616e504b01021403140000000800000021002eb913be1a0300004b0700003b0000000000000000000000a401900a2400757073747265616d2f5175616e74756d416c672f436f72652f426173652f476174652f556e69746172792f5065726d75746174696f6e2e6c65616e504b0102140314000000080000002100e51eb7a756060000a019000037000000000000}
\pessHexLine{0000000000a401030e2400757073747265616d2f5175616e74756d416c672f436f72652f426173652f476174652f556e69746172792f5265696e6465782e6c65616e504b010214031400000008000000210073eb594c730a0000e4280000310000000000000000000000a401ae142400757073747265616d2f5175616e74756d416c672f436f72652f426173652f4c61796f75742f5175616e74756d2e6c6561}
\pessHexLine{6e504b010214031400000008000000210073dd49fe01060000611300003b0000000000000000000000a401701f2400757073747265616d2f5175616e74756d416c672f436f72652f426173652f4c61796f75742f5175616e74756d2f456d62656464696e672e6c65616e504b0102140314000000080000002100084e46a63b020000b1040000430000000000000000000000a401ca252400757073747265616d}
\pessHexLine{2f5175616e74756d416c672f436f72652f426173652f4c61796f75742f5175616e74756d2f456d62656464696e672f41646a6f696e742e6c65616e504b01021403140000000800000021001d239709b0070000e51d0000470000000000000000000000a40166282400757073747265616d2f5175616e74756d416c672f436f72652f426173652f4c61796f75742f5175616e74756d2f456d62656464696e672f}
\pessHexLine{436f6d706f736974696f6e2e6c65616e504b01021403140000000800000021000b785a55fb020000eb060000440000000000000000000000a4017b302400757073747265616d2f5175616e74756d416c672f436f72652f426173652f4c61796f75742f5175616e74756d2f456d62656464696e672f446961676f6e616c2e6c65616e504b0102140314000000080000002100595094059b060000fe1700004400}
\pessHexLine{00000000000000000000a401d8332400757073747265616d2f5175616e74756d416c672f436f72652f426173652f4c61796f75742f5175616e74756d2f456d62656464696e672f4f70657261746f722e6c65616e504b01021403140000000800000021001483cb80cb040000680e00003c0000000000000000000000a401d53a2400757073747265616d2f5175616e74756d416c672f436f72652f426173652f}
\pessHexLine{4c61796f75742f5175616e74756d2f52656c6162656c696e672e6c65616e504b0102140314000000080000002100ff3fdc75a7060000c91c00003b0000000000000000000000a401fa3f2400757073747265616d2f5175616e74756d416c672f436f72652f426173652f4c61796f75742f5175616e74756d2f53656c656374696f6e2e6c65616e504b0102140314000000080000002100154666e6e1070000bd}
\pessHexLine{1700002f0000000000000000000000a401fa462400757073747265616d2f5175616e74756d416c672f436f72652f426173652f4c61796f75742f51756269742e6c65616e504b010214031400000008000000210006fe5ac63a060000d9120000330000000000000000000000a401284f2400757073747265616d2f5175616e74756d416c672f436f72652f426173652f4c61796f75742f5369676e6174757265}
\pessHexLine{2e6c65616e504b0102140314000000080000002100f68b210563030000ed0800002b0000000000000000000000a401b3552400757073747265616d2f5175616e74756d416c672f436f72652f426173652f4d617267696e616c2e6c65616e504b01021403140000000800000021006e6f143d10060000a9170000280000000000000000000000a4015f592400757073747265616d2f5175616e74756d416c672f}
\pessHexLine{436f72652f426173652f4d6f64656c2e6c65616e504b01021403140000000800000021009133406ee80500007f1100002f0000000000000000000000a401b55f2400757073747265616d2f5175616e74756d416c672f436f72652f426173652f4f7261636c652f4d6f64656c2e6c65616e504b0102140314000000080000002100e5b495a7bf040000e20e0000330000000000000000000000a401ea65240075}
\pessHexLine{7073747265616d2f5175616e74756d416c672f436f72652f426173652f4f7261636c652f506c6163656d656e742e6c65616e504b01021403140000000800000021000ca9d2115e030000270800002b0000000000000000000000a401fa6a2400757073747265616d2f5175616e74756d416c672f436f72652f426173652f52656769737465722e6c65616e504b01021403140000000800000021001167c65b9e}
\pessHexLine{010000e10200002e0000000000000000000000a401a16e2400757073747265616d2f5175616e74756d416c672f436f72652f426173652f53746174652f42617369632e6c65616e504b0102140314000000080000002100a2d47fc2f50500000f100000330000000000000000000000a4018b702400757073747265616d2f5175616e74756d416c672f436f72652f426173652f53746174652f4e6f726d616c69}
\pessHexLine{7a65642e6c65616e504b0102140314000000080000002100f74623b7d1040000950e00002d0000000000000000000000a401d1762400757073747265616d2f5175616e74756d416c672f436f72652f426173652f53746174652f507572652e6c65616e504b0102140314000000080000002100ba7c71cc07010000cc010000290000000000000000000000a401ed7b2400757073747265616d2f5175616e7475}
\pessHexLine{6d416c672f436f72652f426173652f54656e736f722e6c65616e504b01021403140000000800000021006a82ac25e7060000c02000002f0000000000000000000000a4013b7d2400757073747265616d2f5175616e74756d416c672f436f72652f426173652f54656e736f722f42617369632e6c65616e504b010214031400000008000000210018637e879b0a0000e12f0000330000000000000000000000a4}
\pessHexLine{016f842400757073747265616d2f5175616e74756d416c672f436f72652f426173652f54656e736f722f4365727469666965642e6c65616e504b0102140314000000080000002100ed6c6ddec8030000700c0000320000000000000000000000a4015b8f2400757073747265616d2f5175616e74756d416c672f436f72652f426173652f54656e736f722f4d657461646174612e6c65616e504b010214031400}
\pessHexLine{0000080000002100834dc9387b0b0000783e0000310000000000000000000000a40173932400757073747265616d2f5175616e74756d416c672f436f72652f426173652f556e6974617279436972637569742e6c65616e504b0102140314000000080000002100b555bcd73e080000a8230000390000000000000000000000a4013d9f2400757073747265616d2f5175616e74756d416c672f436f72652f4261}
\pessHexLine{73652f556e6974617279436972637569742f41646a6f696e742e6c65616e504b0102140314000000080000002100f4c44125680500006a1500003f0000000000000000000000a401d2a72400757073747265616d2f5175616e74756d416c672f436f72652f426173652f556e6974617279436972637569742f41646a6f696e742f44657074682e6c65616e504b0102140314000000080000002100adb4010d5d}
\pessHexLine{05000012130000430000000000000000000000a40197ad2400757073747265616d2f5175616e74756d416c672f436f72652f426173652f556e6974617279436972637569742f41646a6f696e742f5265736f75726365732e6c65616e504b010214031400000008000000210070264edbdb0300009d0c0000380000000000000000000000a40155b32400757073747265616d2f5175616e74756d416c672f436f}
\pessHexLine{72652f426173652f556e6974617279436972637569742f42696e6172792e6c65616e504b0102140314000000080000002100989e4786b9060000b61f00003f0000000000000000000000a40186b72400757073747265616d2f5175616e74756d416c672f436f72652f426173652f556e6974617279436972637569742f42696e6172792f4d6964646c652e6c65616e504b0102140314000000080000002100fe}
\pessHexLine{5ad809440b0000a6360000460000000000000000000000a4019cbe2400757073747265616d2f5175616e74756d416c672f436f72652f426173652f556e6974617279436972637569742f42696e6172792f4d6964646c652f4d61747269782e6c65616e504b01021403140000000800000021004ee978fbdf0400005d1600003f0000000000000000000000a40144ca2400757073747265616d2f5175616e7475}
\pessHexLine{6d416c672f436f72652f426173652f556e6974617279436972637569742f42696e6172792f5072656669782e6c65616e504b010214031400000008000000210055c459ad17070000921a0000460000000000000000000000a40180cf2400757073747265616d2f5175616e74756d416c672f436f72652f426173652f556e6974617279436972637569742f42696e6172792f5072656669782f4d61747269782e}
\pessHexLine{6c65616e504b010214031400000008000000210061a31ec4ea0500005b1e00003f0000000000000000000000a401fbd62400757073747265616d2f5175616e74756d416c672f436f72652f426173652f556e6974617279436972637569742f42696e6172792f5375666669782e6c65616e504b01021403140000000800000021001be21bc4c707000089200000460000000000000000000000a40142dd240075}
\pessHexLine{7073747265616d2f5175616e74756d416c672f436f72652f426173652f556e6974617279436972637569742f42696e6172792f5375666669782f4d61747269782e6c65616e504b0102140314000000080000002100fb64a4e91e0e0000dd5a00003e0000000000000000000000a4016de52400757073747265616d2f5175616e74756d416c672f436f72652f426173652f556e6974617279436972637569742f}
\pessHexLine{42696e6172792f57696474682e6c65616e504b0102140314000000080000002100e0583aa184050000b91100003e0000000000000000000000a401e7f32400757073747265616d2f5175616e74756d416c672f436f72652f426173652f556e6974617279436972637569742f436f6e737472756374696f6e2e6c65616e504b010214031400000008000000210082f7f33ba4040000750d000036000000000000}
\pessHexLine{0000000000a401c7f92400757073747265616d2f5175616e74756d416c672f436f72652f426173652f556e6974617279436972637569742f4c6561662e6c65616e504b01021403140000000800000021008124c5d4770a0000c73e00003a0000000000000000000000a401bffe2400757073747265616d2f5175616e74756d416c672f436f72652f426173652f556e6974617279436972637569742f50687973}
\pessHexLine{6963616c2e6c65616e504b0102140314000000080000002100b46fd6ce79090000352800003b0000000000000000000000a4018e092500757073747265616d2f5175616e74756d416c672f436f72652f426173652f556e6974617279436972637569742f506c6163656d656e742e6c65616e504b0102140314000000080000002100793dca041a030000b1070000440000000000000000000000a40160132500}
\pessHexLine{757073747265616d2f5175616e74756d416c672f436f72652f426173652f556e6974617279436972637569742f506c6163656d656e742f446961676f6e616c2e6c65616e504b0102140314000000080000002100e4660c33da070000db190000430000000000000000000000a401dc162500757073747265616d2f5175616e74756d416c672f436f72652f426173652f556e6974617279436972637569742f50}
\pessHexLine{6c6163656d656e742f456e74726965732e6c65616e504b010214031400000008000000210046bbb335cd030000f50b0000420000000000000000000000a401171f2500757073747265616d2f5175616e74756d416c672f436f72652f426173652f556e6974617279436972637569742f506c6163656d656e742f4d6163726f732e6c65616e504b0102140314000000080000002100182900b50f0a0000dd3600}
\pessHexLine{003d0000000000000000000000a40144232500757073747265616d2f5175616e74756d416c672f436f72652f426173652f556e6974617279436972637569742f5265616c697a6174696f6e2e6c65616e504b01021403140000000800000021001494f35837040000110d0000440000000000000000000000a401ae2d2500757073747265616d2f5175616e74756d416c672f436f72652f426173652f556e6974}
\pessHexLine{617279436972637569742f5265616c697a6174696f6e2f4e61746976652e6c65616e504b0102140314000000080000002100f0b5cf5ab3030000bc0a0000470000000000000000000000a40147322500757073747265616d2f5175616e74756d416c672f436f72652f426173652f556e6974617279436972637569742f5265616c697a6174696f6e2f506c6163656d656e742e6c65616e504b01021403140000}
\pessHexLine{00080000002100c63ffeaa18060000ca1a00003c0000000000000000000000a4015f362500757073747265616d2f5175616e74756d416c672f436f72652f426173652f556e6974617279436972637569742f526566696e656d656e742e6c65616e504b0102140314000000080000002100ba20835054040000cd0d0000460000000000000000000000a401d13c2500757073747265616d2f5175616e74756d41}
\pessHexLine{6c672f436f72652f426173652f556e6974617279436972637569742f526566696e656d656e742f5265736f75726365732e6c65616e504b010214031400000008000000210037232a2b060b00008f3300003a0000000000000000000000a40189412500757073747265616d2f5175616e74756d416c672f436f72652f426173652f556e6974617279436972637569742f53657175656e63652e6c65616e504b01}
\pessHexLine{021403140000000800000021000343972fc9060000a31b00002e0000000000000000000000a401e74c2500757073747265616d2f5175616e74756d416c672f436f72652f426173652f57697265416464726573732e6c65616e504b01021403140000000800000021009bdc74e7c50000000b0100001d0000000000000000000000a401fc532500757073747265616d2f5175616e74756d416c672f496e69742e}
\pessHexLine{6c65616e504b0102140314000000080000002100937d79c6820b0000762800003e0000000000000000000000a401fc542500757073747265616d2f5175616e74756d416c672f5072696d6974697665732f4d41552f4164646974696f6e2f4769646e65792f4269466c69702e6c65616e504b0102140314000000080000002100c45b526dd3060000f8160000420000000000000000000000a401da6025007570}
\pessHexLine{73747265616d2f5175616e74756d416c672f5072696d6974697665732f4d41552f4164646974696f6e2f4769646e65792f436f6d70617269736f6e2e6c65616e504b010214031400000008000000210071cf8d1d93070000181700004d0000000000000000000000a4010d682500757073747265616d2f5175616e74756d416c672f5072696d6974697665732f4d41552f4164646974696f6e2f4769646e6579}
\pessHexLine{2f436f6d70617269736f6e2f41726974686d657469632e6c65616e504b01021403140000000800000021007c273ed7e906000012170000480000000000000000000000a4010b702500757073747265616d2f5175616e74756d416c672f5072696d6974697665732f4d41552f4164646974696f6e2f4769646e65792f436f6d70617269736f6e2f47617465732e6c65616e504b01021403140000000800000021}
\pessHexLine{0064f368e835060000341700004c0000000000000000000000a4015a772500757073747265616d2f5175616e74756d416c672f5072696d6974697665732f4d41552f4164646974696f6e2f4769646e65792f436f6d70617269736f6e2f5265736f75726365732e6c65616e504b0102140314000000080000002100235cc86dc906000052140000420000000000000000000000a401f97d250075707374726561}
\pessHexLine{6d2f5175616e74756d416c672f5072696d6974697665732f4d41552f4164646974696f6e2f4769646e65792f436f6d706c656d656e742e6c65616e504b0102140314000000080000002100471d78a087090000f32300003e0000000000000000000000a40122852500757073747265616d2f5175616e74756d416c672f5072696d6974697665732f4d41552f4164646974696f6e2f4769646e65792f4c61796f}
\pessHexLine{75742e6c65616e504b0102140314000000080000002100aa410e4f840600006a160000450000000000000000000000a401058f2500757073747265616d2f5175616e74756d416c672f5072696d6974697665732f4d41552f4164646974696f6e2f4769646e65792f4d6f64756c61724f66667365742e6c65616e504b010214031400000008000000210025dc81012e0600003612000041000000000000000000}
\pessHexLine{0000a401ec952500757073747265616d2f5175616e74756d416c672f5072696d6974697665732f4d41552f4164646974696f6e2f4769646e65792f5069766f74466c69702e6c65616e504b010214031400000008000000210075aebaaed5060000d9190000410000000000000000000000a401799c2500757073747265616d2f5175616e74756d416c672f5072696d6974697665732f4d41552f416464697469}
\pessHexLine{6f6e2f4769646e65792f5265736f75726365732e6c65616e504b01021403140000000800000021008115b904fe0600008e1b00003d0000000000000000000000a401ada32500757073747265616d2f5175616e74756d416c672f5072696d6974697665732f4d41552f4164646974696f6e2f4769646e65792f536d616c6c2e6c65616e504b010214031400000008000000210061718172c60300001809000044}
\pessHexLine{0000000000000000000000a40106ab2500757073747265616d2f5175616e74756d416c672f5072696d6974697665732f4d41552f4164646974696f6e2f4769646e65792f536d616c6c2f4269466c69702e6c65616e504b0102140314000000080000002100898f0624fd040000a0130000430000000000000000000000a4012eaf2500757073747265616d2f5175616e74756d416c672f5072696d6974697665}
\pessHexLine{732f4d41552f4164646974696f6e2f4769646e65792f536d616c6c2f47617465732e6c65616e504b01021403140000000800000021008026a6bd19060000c3170000440000000000000000000000a4018cb42500757073747265616d2f5175616e74756d416c672f5072696d6974697665732f4d41552f4164646974696f6e2f4769646e65792f536d616c6c2f4f66667365742e6c65616e504b010214031400}
\pessHexLine{000008000000210096fe71e6f50900005d220000460000000000000000000000a40107bb2500757073747265616d2f5175616e74756d416c672f5072696d6974697665732f4d41552f4164646974696f6e2f4852532f426f72726f776564496e6372656d656e742e6c65616e504b0102140314000000080000002100281d62dffe040000e9110000420000000000000000000000a40160c52500757073747265}
\pessHexLine{616d2f5175616e74756d416c672f5072696d6974697665732f4d41552f4164646974696f6e2f4852532f4272696467652f4c61796f75742e6c65616e504b0102140314000000080000002100c954618b7f0a0000b0330000430000000000000000000000a401beca2500757073747265616d2f5175616e74756d416c672f5072696d6974697665732f4d41552f4164646974696f6e2f4852532f427269646765}
\pessHexLine{2f50726f6772616d2e6c65616e504b0102140314000000080000002100e4bf08550c0600001a150000450000000000000000000000a4019ed52500757073747265616d2f5175616e74756d416c672f5072696d6974697665732f4d41552f4164646974696f6e2f4852532f4272696467652f5265736f75726365732e6c65616e504b0102140314000000080000002100ea93d6c037100000884500003a000000}
\pessHexLine{0000000000000000a4010ddc2500757073747265616d2f5175616e74756d416c672f5072696d6974697665732f4d41552f4164646974696f6e2f4852532f43617272792e6c65616e504b0102140314000000080000002100c92dc49e5d09000092210000410000000000000000000000a4019cec2500757073747265616d2f5175616e74756d416c672f5072696d6974697665732f4d41552f4164646974696f}
\pessHexLine{6e2f4852532f43617272792f4272696467652e6c65616e504b0102140314000000080000002100949b6ffa62120000066b0000440000000000000000000000a40158f62500757073747265616d2f5175616e74756d416c672f5072696d6974697665732f4d41552f4164646974696f6e2f4852532f43617272792f506c6163656d656e742e6c65616e504b0102140314000000080000002100021269f16c0900}
\pessHexLine{008b250000440000000000000000000000a4011c092600757073747265616d2f5175616e74756d416c672f5072696d6974697665732f4d41552f4164646974696f6e2f4852532f43617272792f5265736f75726365732e6c65616e504b01021403140000000800000021004a5abfe7e4060000ea1600003f0000000000000000000000a401ea122600757073747265616d2f5175616e74756d416c672f507269}
\pessHexLine{6d6974697665732f4d41552f4164646974696f6e2f4852532f43617272792f537465702e6c65616e504b0102140314000000080000002100545724c839060000a3130000450000000000000000000000a4012b1a2600757073747265616d2f5175616e74756d416c672f5072696d6974697665732f4d41552f4164646974696f6e2f4852532f43617272792f576f726b4c61796f75742e6c65616e504b010214}
\pessHexLine{03140000000800000021006126b58bf3070000c01800003f0000000000000000000000a401c7202600757073747265616d2f5175616e74756d416c672f5072696d6974697665732f4d41552f4164646974696f6e2f4852532f436f6d706c656d656e742e6c65616e504b01021403140000000800000021003f084293f8080000b1220000510000000000000000000000a40117292600757073747265616d2f51}
\pessHexLine{75616e74756d416c672f5072696d6974697665732f4d41552f4164646974696f6e2f4852532f436f6e74726f6c6c65642f426f72726f776564496e6372656d656e742e6c65616e504b0102140314000000080000002100f6bf0f3b89060000801b00005b0000000000000000000000a4017e322600757073747265616d2f5175616e74756d416c672f5072696d6974697665732f4d41552f4164646974696f6e}
\pessHexLine{2f4852532f436f6e74726f6c6c65642f426f72726f776564496e6372656d656e742f5265736f75726365732e6c65616e504b0102140314000000080000002100b71b3fd199070000941b00004a0000000000000000000000a40180392600757073747265616d2f5175616e74756d416c672f5072696d6974697665732f4d41552f4164646974696f6e2f4852532f436f6e74726f6c6c65642f436f6d706c656d}
\pessHexLine{656e742e6c65616e504b010214031400000008000000210088444419e407000056190000410000000000000000000000a40181412600757073747265616d2f5175616e74756d416c672f5072696d6974697665732f4d41552f4164646974696f6e2f4852532f4469727479436f6e74726f6c2e6c65616e504b0102140314000000080000002100afd792043c1000008b590000470000000000000000000000a4}
\pessHexLine{01c4492600757073747265616d2f5175616e74756d416c672f5072696d6974697665732f4d41552f4164646974696f6e2f4852532f496e6372656d656e74506c6163656d656e742e6c65616e504b0102140314000000080000002100b9ae3a3095060000a31a0000420000000000000000000000a401655a2600757073747265616d2f5175616e74756d416c672f5072696d6974697665732f4d41552f416464}
\pessHexLine{6974696f6e2f4852532f4a6f696e506c6163656d656e742e6c65616e504b01021403140000000800000021007221a226dc0500003f1000003d0000000000000000000000a4015a612600757073747265616d2f5175616e74756d416c672f5072696d6974697665732f4d41552f4164646974696f6e2f4852532f4f6e6544697274792e6c65616e504b0102140314000000080000002100e5b947251508000003}
\pessHexLine{1a0000420000000000000000000000a40191672600757073747265616d2f5175616e74756d416c672f5072696d6974697665732f4d41552f4164646974696f6e2f4852532f4f6e6544697274792f426173652e6c65616e504b01021403140000000800000021008c18e5b124070000c9190000430000000000000000000000a40106702600757073747265616d2f5175616e74756d416c672f5072696d697469}
\pessHexLine{7665732f4d41552f4164646974696f6e2f4852532f4f6e6544697274792f47617465732e6c65616e504b0102140314000000080000002100e36bb5f4420700009c1d0000470000000000000000000000a4018b772600757073747265616d2f5175616e74756d416c672f5072696d6974697665732f4d41552f4164646974696f6e2f4852532f4f6e6544697274792f5265736f75726365732e6c65616e504b01}
\pessHexLine{021403140000000800000021008a593c4c790400000c0c0000440000000000000000000000a401327f2600757073747265616d2f5175616e74756d416c672f5072696d6974697665732f4d41552f4164646974696f6e2f4852532f526563757272656e6365426f756e642e6c65616e504b01021403140000000800000021005234c04b4d030000b90a0000490000000000000000000000a4010d842600757073}
\pessHexLine{747265616d2f5175616e74756d416c672f5072696d6974697665732f4d41552f4164646974696f6e2f4852532f5265637572736976652f41726974686d657469632e6c65616e504b0102140314000000080000002100ce5cc5231d0700009c190000440000000000000000000000a401c1872600757073747265616d2f5175616e74756d416c672f5072696d6974697665732f4d41552f4164646974696f6e2f}
\pessHexLine{4852532f5265637572736976652f47617465732e6c65616e504b01021403140000000800000021005393b418f70700007c260000480000000000000000000000a401408f2600757073747265616d2f5175616e74756d416c672f5072696d6974697665732f4d41552f4164646974696f6e2f4852532f5265637572736976652f506c6163656d656e742e6c65616e504b010214031400000008000000210062f5}
\pessHexLine{be1a28050000d4140000430000000000000000000000a4019d972600757073747265616d2f5175616e74756d416c672f5072696d6974697665732f4d41552f4164646974696f6e2f4852532f5265637572736976652f537465702e6c65616e504b0102140314000000080000002100ffd3558ee9060000b71600003a0000000000000000000000a401269d2600757073747265616d2f5175616e74756d416c67}
\pessHexLine{2f5072696d6974697665732f4d41552f4164646974696f6e2f4852532f53706c69742e6c65616e504b010214031400000008000000210091251b619e050000f7110000430000000000000000000000a40167a42600757073747265616d2f5175616e74756d416c672f5072696d6974697665732f4d41552f4164646974696f6e2f4852532f576f726441726974686d657469632e6c65616e504b010214031400}
\pessHexLine{000008000000210003867eb99c070000201e00003a0000000000000000000000a40166aa2600757073747265616d2f5175616e74756d416c672f5072696d6974697665732f4d41552f4164646974696f6e2f54544b2f43617272792e6c65616e504b0102140314000000080000002100ac19a666bf050000cc120000400000000000000000000000a4015ab22600757073747265616d2f5175616e74756d416c}
\pessHexLine{672f5072696d6974697665732f4d41552f4164646974696f6e2f54544b2f436f72726563746e6573732e6c65616e504b010214031400000008000000210070acdd9e11070000e41800003a0000000000000000000000a40177b82600757073747265616d2f5175616e74756d416c672f5072696d6974697665732f4d41552f4164646974696f6e2f54544b2f47617465732e6c65616e504b0102140314000000}
\pessHexLine{080000002100df7bc33624070000a51900003b0000000000000000000000a401e0bf2600757073747265616d2f5175616e74756d416c672f5072696d6974697665732f4d41552f4164646974696f6e2f54544b2f4c61796f75742e6c65616e504b010214031400000008000000210026f96853ca040000fc0f0000400000000000000000000000a4015dc72600757073747265616d2f5175616e74756d416c67}
\pessHexLine{2f5072696d6974697665732f4d41552f4164646974696f6e2f54544b2f4c6f63616c416374696f6e2e6c65616e504b01021403140000000800000021003d11b47dd5060000481400003d0000000000000000000000a40185cc2600757073747265616d2f5175616e74756d416c672f5072696d6974697665732f4d41552f4164646974696f6e2f54544b2f4f766572666c6f772e6c65616e504b010214031400}
\pessHexLine{00000800000021007768aefbc3040000230e0000450000000000000000000000a401b5d32600757073747265616d2f5175616e74756d416c672f5072696d6974697665732f4d41552f4164646974696f6e2f54544b2f4f766572666c6f772f526561646f75742e6c65616e504b01021403140000000800000021004fe1b43b54060000e81a00003c0000000000000000000000a401dbd8260075707374726561}
\pessHexLine{6d2f5175616e74756d416c672f5072696d6974697665732f4d41552f4164646974696f6e2f54544b2f526561646f75742e6c65616e504b01021403140000000800000021001872c3571e0b0000de3500003e0000000000000000000000a40189df2600757073747265616d2f5175616e74756d416c672f5072696d6974697665732f4d41552f4164646974696f6e2f54544b2f5265736f75726365732e6c6561}
\pessHexLine{6e504b0102140314000000080000002100b915286bfd08000027210000400000000000000000000000a40103eb2600757073747265616d2f5175616e74756d416c672f5072696d6974697665732f4d41552f4164646974696f6e2f54544b2f5375627472616374696f6e2e6c65616e504b0102140314000000080000002100c49a9efcc7080000172d00003e0000000000000000000000a4015ef42600757073}
\pessHexLine{747265616d2f5175616e74756d416c672f5072696d6974697665732f4d41552f4164646974696f6e2f54544b2f556e636f6d707574652e6c65616e504b0102140314000000080000002100d683bf35da060000141d00003e0000000000000000000000a40181fd2600757073747265616d2f5175616e74756d416c672f5072696d6974697665732f4d41552f4164646974696f6e2f54544b2f586f722f436861}
\pessHexLine{696e2e6c65616e504b01021403140000000800000021008edf5d0df4040000e31100003f0000000000000000000000a401b7042700757073747265616d2f5175616e74756d416c672f5072696d6974697665732f4d41552f4164646974696f6e2f54544b2f586f722f5374616765732e6c65616e504b010214031400000008000000210075bd4b711206000036130000570000000000000000000000a401080a}
\pessHexLine{2700757073747265616d2f5175616e74756d416c672f5072696d6974697665732f4d41552f4d756c7469706c69636174696f6e2f416363756d756c6174652f4769646e65792f43616e6f6e6963616c53746167652e6c65616e504b01021403140000000800000021009d1684d5e505000074110000500000000000000000000000a4018f102700757073747265616d2f5175616e74756d416c672f5072696d69}
\pessHexLine{74697665732f4d41552f4d756c7469706c69636174696f6e2f416363756d756c6174652f4769646e65792f436172726965722e6c65616e504b0102140314000000080000002100f70b295e991200002f5d0000580000000000000000000000a401e2162700757073747265616d2f5175616e74756d416c672f5072696d6974697665732f4d41552f4d756c7469706c69636174696f6e2f416363756d756c6174}
\pessHexLine{652f4769646e65792f436f6e74726f6c50757368646f776e2e6c65616e504b01021403140000000800000021002985ab697602000047050000520000000000000000000000a401f1292700757073747265616d2f5175616e74756d416c672f5072696d6974697665732f4d41552f4d756c7469706c69636174696f6e2f416363756d756c6174652f4769646e65792f5265676973746572732e6c65616e504b01}
\pessHexLine{021403140000000800000021006179b5504d070000ac190000530000000000000000000000a401d72c2700757073747265616d2f5175616e74756d416c672f5072696d6974697665732f4d41552f4d756c7469706c69636174696f6e2f416363756d756c6174652f4769646e65792f536d616c6c53746167652e6c65616e504b010214031400000008000000210067e2ebdd2109000086220000550000000000}
\pessHexLine{000000000000a40195342700757073747265616d2f5175616e74756d416c672f5072696d6974697665732f4d41552f4d756c7469706c69636174696f6e2f416363756d756c6174652f4769646e65792f536f757263654c61796f75742e6c65616e504b0102140314000000080000002100347d597e02060000e31300004e0000000000000000000000a401293e2700757073747265616d2f5175616e74756d41}
\pessHexLine{6c672f5072696d6974697665732f4d41552f4d756c7469706c69636174696f6e2f416363756d756c6174652f4769646e65792f53746167652e6c65616e504b0102140314000000080000002100dc41bbe6ec0b000014390000580000000000000000000000a40197442700757073747265616d2f5175616e74756d416c672f5072696d6974697665732f4d41552f4d756c7469706c69636174696f6e2f416363}
\pessHexLine{756d756c6174652f4769646e65792f53746167652f506c6163656d656e742e6c65616e504b01021403140000000800000021004a68d63fa4040000730e00004f0000000000000000000000a401f9502700757073747265616d2f5175616e74756d416c672f5072696d6974697665732f4d41552f4d756c7469706c69636174696f6e2f416363756d756c6174652f4769646e65792f5374616765732e6c65616e}
\pessHexLine{504b0102140314000000080000002100de1f744111050000930f0000300000000000000000000000a4010a562700757073747265616d2f5175616e74756d416c672f5072696d6974697665732f5146542f4c6f776572696e672e6c65616e504b0102140314000000080000002100b5dc642a0d0600005a1400003a0000000000000000000000a401695b2700757073747265616d2f5175616e74756d416c672f}
\pessHexLine{5072696d6974697665732f5146542f4c6f776572696e672f5265736f75726365732e6c65616e504b010214031400000008000000210085ba10087a1400007b480000330000000000000000000000a401ce612700757073747265616d2f5175616e74756d416c672f5072696d6974697665732f5146542f4d617468656d61746963732e6c65616e504b0102140314000000080000002100f8f73beb590800006c}
\pessHexLine{2100003e0000000000000000000000a40199762700757073747265616d2f5175616e74756d416c672f5072696d6974697665732f5146542f4d617468656d61746963732f426974526576657273652e6c65616e504b01021403140000000800000021009b01f291c907000037160000400000000000000000000000a4014e7f2700757073747265616d2f5175616e74756d416c672f5072696d6974697665732f}
\pessHexLine{5146542f4d617468656d61746963732f5068617365466163746f72732e6c65616e504b0102140314000000080000002100909737104d020000da0400002e0000000000000000000000a40175872700757073747265616d2f5175616e74756d416c672f5072696d6974697665732f5146542f4e61746976652e6c65616e504b01021403140000000800000021000b4c801cdb020000a60700003c000000000000}
\pessHexLine{0000000000a4010e8a2700757073747265616d2f5175616e74756d416c672f5072696d6974697665732f5146542f4e61746976652f466f75726965724d61747269782e6c65616e504b0102140314000000080000002100cc15eaaff0010000ea030000360000000000000000000000a401438d2700757073747265616d2f5175616e74756d416c672f5072696d6974697665732f5146542f4e61746976652f49}
\pessHexLine{6e76657273652e6c65616e504b0102140314000000080000002100c8b3e7abcb02000054070000440000000000000000000000a401878f2700757073747265616d2f5175616e74756d416c672f5072696d6974697665732f5146542f4e61746976652f496e76657273652f466f75726965724d61747269782e6c65616e504b01021403140000000800000021009701f3a2ee010000310400003d000000000000}
\pessHexLine{0000000000a401b4922700757073747265616d2f5175616e74756d416c672f5072696d6974697665732f5146542f4e61746976652f496e76657273652f4d61747269782e6c65616e504b01021403140000000800000021003d1a9368390300009c090000400000000000000000000000a401fd942700757073747265616d2f5175616e74756d416c672f5072696d6974697665732f5146542f4e61746976652f}
\pessHexLine{496e76657273652f5265736f75726365732e6c65616e504b0102140314000000080000002100986cd2d2fe030000320c0000350000000000000000000000a40194982700757073747265616d2f5175616e74756d416c672f5072696d6974697665732f5146542f4e61746976652f4d61747269782e6c65616e504b0102140314000000080000002100b3182ddf7c0200004a0500003800000000000000000000}
\pessHexLine{00a401e59c2700757073747265616d2f5175616e74756d416c672f5072696d6974697665732f5146542f4e61746976652f5265736f75726365732e6c65616e504b0102140314000000080000002100f3126ec1a90400002f0e0000310000000000000000000000a401b79f2700757073747265616d2f5175616e74756d416c672f5072696d6974697665732f5146542f5072696d69746976652e6c65616e504b}
\pessHexLine{010214031400000008000000210009b915d2fe040000970f00002e0000000000000000000000a401afa42700757073747265616d2f5175616e74756d416c672f5072696d6974697665732f5146542f536f757263652e6c65616e504b01021403140000000800000021009c56d753270500007b1400003c0000000000000000000000a401f9a92700757073747265616d2f5175616e74756d416c672f5072696d}
\pessHexLine{6974697665732f5146542f536f757263652f42696e617279456e74726965732e6c65616e504b0102140314000000080000002100e69ff297860300002e0a00003c0000000000000000000000a4017aaf2700757073747265616d2f5175616e74756d416c672f5072696d6974697665732f5146542f536f757263652f466f75726965724d61747269782e6c65616e504b010214031400000008000000210064cd}
\pessHexLine{2803a2050000901000003d0000000000000000000000a4015ab32700757073747265616d2f5175616e74756d416c672f5072696d6974697665732f5146542f536f757263652f4c656164696e67456e74726965732e6c65616e504b0102140314000000080000002100e716c72cfe030000700c0000350000000000000000000000a40157b92700757073747265616d2f5175616e74756d416c672f5072696d69}
\pessHexLine{74697665732f5146542f536f757263652f4d61747269782e6c65616e504b01021403140000000800000021001197a80849040000e10b00003b0000000000000000000000a401a8bd2700757073747265616d2f5175616e74756d416c672f5072696d6974697665732f5146542f536f757263652f4e6f537761704d61747269782e6c65616e504b0102140314000000080000002100be688f017d040000f60c00}
\pessHexLine{003a0000000000000000000000a4014ac22700757073747265616d2f5175616e74756d416c672f5072696d6974697665732f5146542f536f757263652f50686173654d61747269782e6c65616e504b0102140314000000080000002100c1e5336f1c040000830c0000380000000000000000000000a4011fc72700757073747265616d2f5175616e74756d416c672f5072696d6974697665732f5146542f536f}
\pessHexLine{757263652f5072696d69746976652e6c65616e504b01021403140000000800000021009bd194a19b0400007f120000390000000000000000000000a40191cb2700757073747265616d2f5175616e74756d416c672f5072696d6974697665732f5146542f536f757263652f526563757272656e63652e6c65616e504b010214031400000008000000210010e0c77402050000ef12000038000000000000000000}
\pessHexLine{0000a40183d02700757073747265616d2f5175616e74756d416c672f5072696d6974697665732f5146542f536f757263652f5265736f75726365732e6c65616e504b0102140314000000080000002100ff966e80ed070000cd1d0000360000000000000000000000a401dbd52700757073747265616d2f5175616e74756d416c672f5072696d6974697665732f5146542f536f757263652f526576657273652e}
\pessHexLine{6c65616e504b0102140314000000080000002100895d73be2d0900000f2500003d0000000000000000000000a4011cde2700757073747265616d2f5175616e74756d416c672f5072696d6974697665732f5146542f536f757263652f526576657273652f4c61796f75742e6c65616e504b010214031400000008000000210062d9c105b9040000331000003d0000000000000000000000a401a4e72700757073}
\pessHexLine{747265616d2f5175616e74756d416c672f5072696d6974697665732f5146542f536f757263652f526576657273652f4d61747269782e6c65616e504b01021403140000000800000021006e037f3d3e050000b50f00003a0000000000000000000000a401b8ec2700757073747265616d2f5175616e74756d416c672f5072696d6974697665732f5146542f536f757263652f5461696c456e74726965732e6c65}
\pessHexLine{616e504b0102140314000000080000002100e1f22c8bdc030000050b0000330000000000000000000000a4014ef22700757073747265616d2f5175616e74756d416c672f5574696c2f426f6f6c2f4469727479436f6e6a756e6374696f6e2e6c65616e504b01021403140000000800000021003b9954e51b0f000053500000320000000000000000000000a4017bf62700757073747265616d2f5175616e7475}
\pessHexLine{6d416c672f5574696c2f436c6173736963616c2f41726974686d657469632e6c65616e504b01021403140000000800000021005dc6f14c1919000065660000250000000000000000000000a401e6052800757073747265616d2f5175616e74756d416c672f5574696c2f436f6d706c65782e6c65616e504b0102140314000000080000002100604fe6f36f070000fc190000240000000000000000000000a401}
\pessHexLine{421f2800757073747265616d2f5175616e74756d416c672f5574696c2f46696e506f772e6c65616e504b01021403140000000800000021005b20a8b19f03000043090000300000000000000000000000a401f3262800757073747265616d2f5175616e74756d416c672f5574696c2f46696e506f772f42696e61727942617369732e6c65616e504b0102140314000000080000002100e73012e4fd0200008709}
\pessHexLine{0000370000000000000000000000a401e02a2800757073747265616d2f5175616e74756d416c672f5574696c2f46696e506f772f42696e61727942617369732f417070656e642e6c65616e504b0102140314000000080000002100a12945a0c102000026060000350000000000000000000000a401322e2800757073747265616d2f5175616e74756d416c672f5574696c2f46696e506f772f42696e61727942}
\pessHexLine{617369732f506169722e6c65616e504b0102140314000000080000002100810d26c21b050000900f00002f0000000000000000000000a40146312800757073747265616d2f5175616e74756d416c672f5574696c2f46696e506f772f426974526576657273652e6c65616e504b01021403140000000800000021006c22e427d6040000e80f0000340000000000000000000000a401ae36280075707374726561}
\pessHexLine{6d2f5175616e74756d416c672f5574696c2f46696e506f772f576972655065726d75746174696f6e2e6c65616e504b01021403140000000800000021000b8f67f5b3090000cf1e0000330000000000000000000000a401d63b2800757073747265616d2f5175616e74756d416c672f5574696c2f4e61742f42696e6172792f41726974686d657469632e6c65616e504b0102140314000000080000002100c17c}
\pessHexLine{7db9dc070000c91d00002c0000000000000000000000a401da452800757073747265616d2f5175616e74756d416c672f5574696c2f4e61742f466978656457696474682e6c65616e504b010214031400000008000000210071edc166b90700003c1a00003f0000000000000000000000a401004e2800757073747265616d2f5175616e74756d416c672f5574696c2f4e61742f466978656457696474682f4d6f}
\pessHexLine{64756c61722f416363756d756c6174652e6c65616e504b0102140314000000080000002100c2ac2e64ec0500009e150000440000000000000000000000a40116562800757073747265616d2f5175616e74756d416c672f5574696c2f4e61742f466978656457696474682f4d6f64756c61722f576f72642f416363756d756c6174652e6c65616e504b010214031400000008000000210062aecca1be06000004}
\pessHexLine{1a0000370000000000000000000000a401645c2800757073747265616d2f5175616e74756d416c672f5574696c2f4e61742f466978656457696474682f5069766f742f466c69702e6c65616e504b01021403140000000800000021003cb67a554f0800008b210000370000000000000000000000a40177632800757073747265616d2f5175616e74756d416c672f5574696c2f4e61742f466978656457696474}
\pessHexLine{682f5069766f742f576f72642e6c65616e504b0102140314000000080000002100fb114a5f420500001e0e00002d0000000000000000000000a4011b6c2800757073747265616d2f5175616e74756d416c672f5574696c2f52657369647565456e636f64696e672e6c65616e504b0102140314000000080000002100f11860156a0f00004a2c0000300000000000000000000000a401a8712800757073747265}
\pessHexLine{616d2f76656e646f725f6c6963656e7365732f4c65616e5f5175616e74756d416c675f4c4943454e5345504b0102140314000000080000002100be5fc31988450000b64f0100360000000000000000000000a40160812800757073747265616d2f76656e646f725f6c6963656e7365732f4c65616e5f5175616e74756d416c675f4d414e49464553542e6a736f6e504b010214031400000008000000210096e1}
\pessHexLine{0d73880f000080310000090000000000000000000000a4013cc728007665726966792e7079504b0506000000005f045f041a7e0100ebd628000000}
\pessHexLine{>}
\immediate\closeout\pessHexOutput
\pdfcompresslevel=0
\immediate\pdfobj stream attr {
  /Type /EmbeddedFile /Subtype /\pdfescapename{application/zip}
  /Filter /ASCIIHexDecode /Params << /Size 2774299 >>
} file {pess-lean.hex}
\edef\pessStream{\the\pdflastobj}
\immediate\pdfobj{<< /Type /Filespec /F (pess-lean.zip) /UF (pess-lean.zip)
  /Desc (Lean proof sources and verification reports) /EF << /F \pessStream\space 0 R >> >>}
\pdfnames{/EmbeddedFiles << /Names [(pess-lean.zip) \the\pdflastobj\space 0 R] >>}
\endgroup

\maketitle
\begin{abstract}
The Pigeonhole Equal Subset Sum problem (PESS) asks, given $n$ positive integers with sum below $2^n-1$, for two distinct subsets with the same sum. A solution exists by the pigeonhole principle, since $2^n$ subsets have fewer than $2^n$ possible sums; the difficulty is to find one. The best known classical algorithm takes time $O^*(2^{n/3})$, and no quantum algorithm is known to beat it without a large quantum memory, an idealised resource.

We show that a quantum computer can learn the shared sum before it has found either subset. The idea: subtract one from the number of subsets with each sum. Every sum attained once cancels, and what remains, the excess, has a Fourier transform that is a simple product. From it a quantum computer can sample a shared sum, quickly when such sums are rare; when they are common, random subsets soon collide anyway. Classical tables recover the two subsets.

This alone breaks the classical barrier: we solve PESS in time $O^*(2^{0.281n})$ with ordinary classical memory and polynomially many qubits. With quantum random-access classical memory (QRACM) we reach $O^*(2^{0.22n})$ on every instance, below the classical time $2^{n/4}$ known in the average case and conjectured for the worst case.
\end{abstract}

\clearpage % title page: title, author and abstract only

\section{Introduction}\label{sec:intro}

If ten pigeons sit in nine holes, two of them share a hole. This is the pigeonhole principle. It guarantees that such a pair exists, but it does not say where to find it.

Sums of subsets are the cleanest example. Let $a_1,\dots,a_n$ be positive integers that satisfy the \emph{promise} $a_1+\dots+a_n<2^n-1$. The pigeons are the $2^n$ subsets of these numbers, and the holes are their sums, of which fewer than $2^n$ are possible. So two distinct subsets have the same sum; such a pair is a \emph{collision}. The \emph{Pigeonhole Equal Subset Sum} problem (PESS) asks for one. Papadimitriou~\cite{Pap94} introduced it as a problem in $\mathsf{PPP}$, the class of search problems whose solutions exist by the pigeonhole principle. It is not known to be solvable in polynomial time, nor to be $\mathsf{PPP}$-complete~\cite{Pap94,BJPPR19}.

The best known classical algorithm takes time $\Ostar(2^{n/3})$~\cite{JWZ25}, where $\Ostar(\cdot)$ hides polynomial factors; whether this can be improved is an open question~\cite{JWZ25}. The best earlier quantum algorithm takes time $\Ostar(2^{2n/5})$: it is slower, and it stores exponentially many values in a quantum memory~\cite{AHJKS22}. So does a concurrent report of time $\Ostar(2^{3n/11})$~\cite{Sen26}; see \cref{sec:related}.

We show that a quantum computer can learn the sum that two subsets share before it has found either subset. This alone breaks the classical barrier for PESS, and needs no quantum memory: polynomially many qubits suffice. The principle is simple. Count the subsets that attain each sum, and subtract one from every count. Every sum attained once drops to zero, and only the collisions remain. A quantum computer can sample from the rest; with a single collision this takes polynomial time. Classical tables recover both subsets.

\subsection{Results}\label{sec:results}

Our results differ in the memory that the algorithm may use. There are three kinds.
\begin{itemize}
\item \emph{Ordinary} memory is that of a classical computer. It is read one cell at a time.
\item Quantum random-access classical memory (QRACM)~\cite{Kup13} is a classical table read by a quantum computer \emph{in superposition}, many cells at once: idealised and much stronger.
\item Quantum random-access quantum memory (QRAQM)~\cite{AHJKS22,CKLM26} holds quantum states in its cells and is stronger still. The earlier quantum algorithms use it; ours do not.
\end{itemize}
Next to PESS we treat its \emph{modular} variant~\cite{AHJKS22}. There the numbers are arbitrary integers, and two distinct subsets whose sums agree modulo a given $q<2^n$ are sought. This variant contains PESS: with $q=1+\sum_ia_i$ no sum wraps around. All bounds hold in the worst case, and \cref{tab:results} lists them. Our main results need only ordinary memory.

\begin{theorem}\label{thm:modular}
Two distinct subsets whose sums agree modulo $q<2^n$ can be found with probability at least $2/3$ in quantum time $\Ostar(q^{0.36})$ with as many words of ordinary memory and polynomially many qubits.
\end{theorem}

\begin{theorem}\label{thm:integer}
PESS can be solved with probability at least $2/3$ in quantum time $\Ostar(2^{0.281n})$ with as many words of ordinary memory and polynomially many qubits.
\end{theorem}

So the exponent drops from $1/3$ to $0.281$ for PESS and from $1/2$ to $0.36$ for the modular variant. Both are below all earlier work in \cref{tab:results}, classical and quantum. The quantum computer stays small: the tables are built and read classically, never inside a quantum computation, so polynomially many qubits suffice. It is also rarely needed. Only instances close to the numbers $1,2,4,\dots,2^{n-1}$, which have no collision and just miss the promise, require it; on all other instances our algorithm for PESS is classical (\cref{cor:classical}).

If the tables may be read in superposition, both bounds improve.

\begin{theorem}\label{thm:qracm}
With polynomially many qubits and as many cells of QRACM as the running time, (a)~two distinct subsets whose sums agree modulo $q<2^n$ can be found with probability at least $2/3$ in quantum time $\Ostar(q^{11/40})$, and (b)~PESS can be solved with probability at least $2/3$ in quantum time $\Ostar(2^{11n/50})$.
\end{theorem}

The bound $2^{11n/50}=2^{0.22n}$ with QRACM holds on every instance. A classical algorithm of~\cite{BDJRW26} takes time $\Ostar(2^{n/4})$ on $n$ random numbers of about $n$ bits, where it succeeds with probability $\Omega(n^{-2})$, and its authors conjecture this time for PESS in the worst case. Ours are upper bounds, not separations: no lower bound excludes classical algorithms this fast.

\begin{table}[t]
\centering
\caption{Worst-case running times up to polynomial factors; decimal exponents are exact or rounded up. The bound $q^{0.453}$ follows from the bound $2^{0.453n}$ of~\cite{CKLM26} by keeping about $\log_2q$ numbers; the quantum algorithm of~\cite{AHJKS22} is for PESS only.}\label{tab:results}
\small
\begin{tabular}{@{}llll@{}}
\toprule
& Large memory & Sums modulo $q$ & PESS\\
\midrule
Earlier work, classical & none & -- & $2^{2n/3}$~\cite{JWZ25}\\
Earlier work, classical & ordinary & $q^{1/2}$~\cite{AHJKS22} & $2^{n/3}$~\cite{JWZ25}\\
Earlier work, quantum & QRAQM & $q^{0.453}$~\cite{CKLM26} & $2^{2n/5}$~\cite{AHJKS22}\\
Concurrent report, quantum & QRAQM & -- & $2^{3n/11}$~\cite{Sen26}\\
\midrule
\multicolumn{4}{@{}l}{This paper: sample a value attained twice, then recover two inputs by}\\
\quad a search over all inputs (\cref{cor:general}) & none & $q^{1/2}$ & $2^{n/2}$\\
\quad classical tables (\cref{thm:modular,thm:integer}) & ordinary & $q^{0.36}$ & $2^{0.281n}$\\
\quad tables read in superposition (\cref{thm:qracm}) & QRACM & $q^{0.275}$ & $2^{0.22n}$\\
\bottomrule
\end{tabular}
\end{table}

\subsection{The idea: sampling the excess}\label{sec:idea}

\begin{figure}[b]
\centering
\begin{tikzpicture}[font=\small,>=stealth]
% Left: counts and excess of the sums of subsets of 1,2,3 modulo 7. Right: absolute values of their Fourier transforms.
% One unit of height is 0.24cm in both panels; the bar of height 8 is cut. The shaded band marks the coefficient t=0.
\def\xr{6.3}
\fill[black!7] (\xr+0.02,-0.04) rectangle (\xr+0.53,1.37);
\node at (1.925,1.58) {values $v$};
\node at (\xr+1.925,1.58) {Fourier transform, absolute values};
\node[anchor=east] at (-0.2,0.82) {counts};
\node[anchor=east] at (-0.2,0.12) {excess};
\foreach \x in {0,\xr} \foreach \y in {0,0.7} \draw[black!55] (\x-0.08,\y) -- (\x+3.93,\y);
\foreach \v/\c in {0/1,1/1,2/1,3/2,4/1,5/1,6/1}
  \fill[black!35] (0.55*\v+0.105,0.7) rectangle +(0.34,0.24*\c);
\fill[black] (0.55*3+0.105,0) rectangle +(0.34,0.24);
\fill[black!35] (\xr+0.105,0.7) rectangle +(0.34,0.62);
\draw[white,line width=0.9pt] (\xr+0.07,0.95) -- (\xr+0.48,1.02) (\xr+0.07,1.03) -- (\xr+0.48,1.1);
\node[anchor=west,font=\footnotesize] at (\xr+0.46,1.2) {$8$};
\foreach \t in {1,...,6} \fill[black!35] (\xr+0.55*\t+0.105,0.7) rectangle +(0.34,0.24);
\foreach \t in {0,...,6} \fill[black] (\xr+0.55*\t+0.105,0) rectangle +(0.34,0.24);
\foreach \v in {0,...,6} {
  \node[below=1pt,font=\footnotesize] at (0.55*\v+0.275,0) {$\v$};
  \node[below=1pt,font=\footnotesize] at (\xr+0.55*\v+0.275,0) {$\v$};
}
\draw[->] (5.1,0.87) -- (5.1,0.26) node[midway,right=1pt] {$-1$};
\end{tikzpicture}
\caption{Sums of the subsets of $1,2,3$ modulo $7$. Left: subtracting one from every count leaves only the sum $3$. Right: the absolute values of $P(w)$ and $E(w)$ at the seven points $w$ with $w^7=1$; $0$ is $w=1$ (shaded). Only $P(1)=8$, the number of subsets, changes, to $1$. Each $E(w)=w^3$ has absolute value $1$; its direction, the phase, carries the $3$.}\label{fig:idea}
\end{figure}
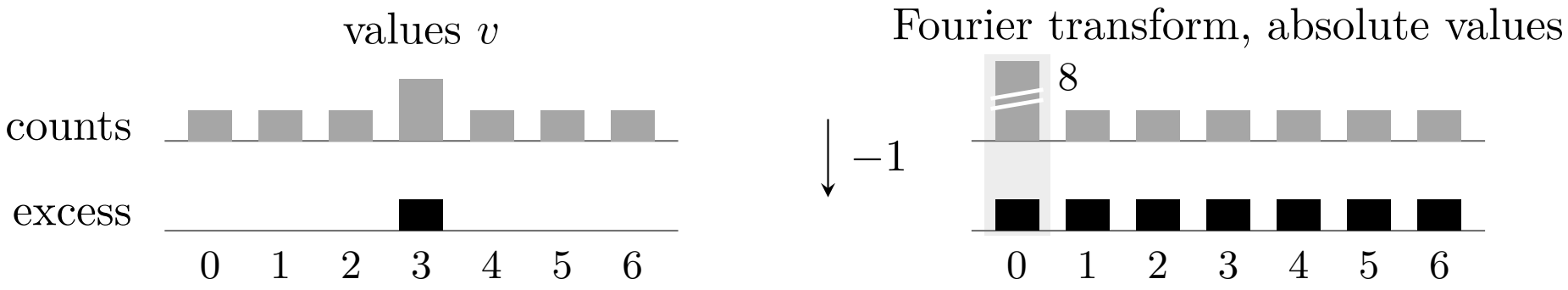

How can a sum be found before the subsets that share it? View the sum as a function: its \emph{inputs} are the subsets and its \emph{values} are their sums. Take the numbers $1,2,3$. Their eight subsets have the sums $0,1,2,3,3,4,5,6$, so $\{3\}$ and $\{1,2\}$ collide. Counting how often each value occurs and subtracting one from every count gives the \emph{excess}: it is zero on every value attained once, so only the collision remains (\cref{fig:idea}).

All counts fit in one short product. Every number is in a subset or not, so multiplying out $P(x)=(1+x)(1+x^2)(1+x^3)=1+x+x^2+2x^3+x^4+x^5+x^6$ gives one term $x^v$ for each subset with sum $v$: the coefficient of $x^v$ is the count of $v$. Subtracting one from every count leaves $E(x)=P(x)-(1+x+\dots+x^6)=x^3$, the excess. Expanding $P$ lists all subsets, but evaluating it at a point takes one multiplication per number. The excess is as easy to evaluate at the seven points $w$ with $w^7=1$ (\cref{fig:idea}): $E(1)=P(1)-7=1$, and at every other $w$, $1+w+\dots+w^6=(w^7-1)/(w-1)=0$, so $E(w)=P(w)$. For sums modulo $q$ the same holds at the $q$ points with $w^q=1$; these values are its Fourier transform (\cref{lem:cancel}).

A quantum computer prepares a state with these values as amplitudes and applies the inverse quantum Fourier transform, which turns the values of a polynomial at these points back into its coefficients. Measuring then returns a value with probability proportional to its squared excess, here always $3$. This \emph{excess sampler} never lists the subsets, and it needs only polynomially many qubits and no other memory. It takes about $\sqrt F$ steps, where the \emph{surplus} $F$ is the number of inputs minus the number of values attained (\cref{thm:sampler}); the surplus is small when collisions are few. The method works for every sum of independent parts in a finite abelian group with no more elements than inputs.

The sampler returns a value, not the two inputs, and whether the value is attained twice is seen only when inputs are recovered. So our algorithms follow one scheme. If collisions are few, sample a value attained twice, then \emph{recover} two inputs with this value. If collisions are many, sampling is slow but not needed: random inputs soon collide, by the birthday paradox.

Our results differ in how inputs are recovered: by a quantum search over all inputs~\cite{Gro96} (\cref{cor:general}), or from tables compressed by the representation technique~\cite{HGJ10,BCJ11}, read classically (\cref{thm:modular,thm:integer}) or in superposition (\cref{thm:qracm}). With QRACM the sampler can also use a table, and it is then fast for any number of collisions (\cref{lem:sample}).

\subsection{Related work}\label{sec:related}

\subparagraph{Finding collisions.} A quantum algorithm that can only evaluate a function with a single collision among its $M$ inputs needs about $M^{2/3}$ evaluations~\cite{AS04,Amb05}, even when the collision is guaranteed~\cite{PHD26}. The quantum walk of Ambainis~\cite{Amb07} attains this with about as many values in a quantum memory. With little memory about $M$ evaluations are the best known, and necessary for a natural class of algorithms on functions with many more values than inputs~\cite{MZ26}. Ours use that the function is a sum of independent parts.

\subparagraph{PESS and Subset Sum.} Classically, dynamic programming or meet in the middle solves PESS in time $\Ostar(2^{n/2})$~\cite{HS74,AHJKS22,JW24}, and Jin and Wu~\cite{JW24} and Jin, Williams and Zhang~\cite{JWZ25} brought this down to $\Ostar(2^{n/3})$. The latter also ask whether the bound $\Ostar(2^{n/2})$ for the modular variant can be improved; \cref{thm:modular} does so with a quantum computer. When all numbers are $2^{o(n)}$, Bhati et~al.~\cite{BDJRW26} solve PESS deterministically in time $\mathrm{poly}(n)\,(\max_ia_i)^{o(1)}$. For Subset Sum itself, the best worst-case quantum exponent is $2/7>0.281$, with QRAQM~\cite{CKLM26}.

\subparagraph{Our techniques.} To our knowledge, sampling in proportion to the squared excess is new. So are the sampler with a prepared factor (\cref{lem:sample}), the choice of the modulus in \cref{lem:near} and the algorithms without QRACM. The excess refines the surplus, a parameter of~\cite{JW24,JWZ25}, and the product formula for the counts is used classically in~\cite{LN10}. The sampler with a prepared factor follows the pattern of Regev's reduction~\cite{Reg09} and of~\cite{CLZ22,JSW25}: compute a function, erase its input with a decoder, apply the Fourier transform. Its decoder is a table; the basic sampler needs none. The tables follow~\cite{HS74,BCJ11,HGJ10,AHJKS22}, the collision search~\cite{AHJKS22,BHT98,JW24}, and the reduction for instances far from $1,2,4,\dots,2^{n-1}$~\cite{JWZ25}.

\subparagraph{Concurrent work.} Independently and concurrently, Senge~\cite[Section~10.24.8]{Sen26} reports a quantum algorithm for PESS in time $\Ostar(2^{3n/11})$ with QRAQM, and states that the methods of~\cite{JWZ25} and~\cite{AHJKS22} combine to time $\Ostar(2^{2n/7})$. The focus of the present work is different: we develop a general Fourier-based technique for sampling multiply attained values of additive functions, with polynomially many qubits and no other memory. For PESS it yields algorithms in time $\Ostar(2^{0.281n})$ with ordinary classical memory and $\Ostar(2^{0.22n})$ with QRACM.

\subparagraph{Organisation.} \Cref{sec:excess,sec:modular,sec:pess,sec:qracm} each add an ingredient and prove a theorem. \Cref{app:tools} has the tools, \cref{app:modular,app:pess,app:qracm} prove the lemmas, \cref{app:checked} lists the machine checks.

\section{The excess sampler}\label{sec:excess}

This section turns the idea of \cref{sec:idea} into an algorithm, the first ingredient of our results, and follows the running example $1,2,3$ throughout. The excess can be sampled (\cref{thm:sampler}), and a search over all inputs then finds collisions without large memory (\cref{cor:general}).

\subparagraph{Inputs, values and counts.} Let $a_1,\dots,a_\ell$ be integers, later some of the $n$ numbers of an instance, and let $q<2^\ell$. The $M=2^\ell$ subsets are the \emph{inputs} $x\in\{0,1\}^\ell$, and the \emph{value} of $x$ is its sum modulo $q$, $g(x)=\sum_ia_ix_i\bmod q$, one of the \emph{residues} $0,\dots,q-1$. As $M>q$, two distinct inputs have the same value, a \emph{collision}. This covers the modular variant, and PESS with $q=1+\sum_ia_i$, where no sum wraps around. The \emph{count} $f_v$ is the number of inputs with value $v$. In the example, $q=7$, $M=8$, and the counts are $(1,1,1,2,1,1,1)$.

A register of qubits can hold a \emph{superposition} $\sum_t\alpha_t\ket t$ of numbers $t$ with complex \emph{amplitudes} $\alpha_t$, and measuring it gives $t$ with probability $|\alpha_t|^2$. Putting all inputs in equal superposition and measuring their value gives $v$ with probability $f_v/M$: in the example the shared sum $3$ only with probability $2/8$, and with few collisions almost always a value attained once. We want one attained twice.

\subparagraph{The excess.} Subtracting one from every count removes the values attained once: the \emph{excess} $E_v=f_v-1$ is $0$ on a value attained once, positive on a value attained at least twice, and $-1$ on a residue that is not attained. In the example it is $(0,0,0,1,0,0,0)$; for the numbers $1,1,1$ modulo $7$ the counts are $(1,3,3,1,0,0,0)$ and the excess is $(0,2,2,0,-1,-1,-1)$. The \emph{surplus} $F$~\cite{JW24,JWZ25}, the number of inputs minus the number of values attained, measures how many collisions there are: here $1$ and $4$. Most of the excess sits on collisions:
\begin{equation}\label{eq:norms}
\sum_{f_v\ge2}E_v^2\ \ge\ F\ \ge\sum_{f_v=0}E_v^2 .
\end{equation}
Indeed, the positive entries of the excess add up to $F$, and each is at most its square; and as there are at least as many inputs as residues, at most $F$ residues are not attained. So $\|E\|^2=\sum_vE_v^2\ge F$, at least half of it on values attained at least twice, and the absolute values of the excess add up to at most $2F$. Sampling $v$ in proportion to $E_v^2$ thus gives such a value with probability at least $1/2$.

\subparagraph{Its values at the points $w$.} As in \cref{sec:idea}, we never write the excess down but evaluate it at the $q$ points $w$ with $w^q=1$, the powers of $\omega=e^{2\pi i/q}$. Its value at $w=\omega^t$ is $X_t=\sum_vE_v\,\omega^{tv}$, and $X_0,\dots,X_{q-1}$ form its \emph{Fourier transform}.

\begin{lemma}[Cancellation]\label{lem:cancel}
We have $X_0=M-q$ and, for $t\ne0$,
\begin{equation}\label{eq:product}
X_t=\prod_{i=1}^\ell\big(1+\omega^{ta_i}\big).
\end{equation}
Moreover $|X_t|\le2F$ for every $t$, and $\sum_t|X_t|^2=q\,\|E\|^2$.
\end{lemma}

\begin{proof}
Expanding the product chooses, for each $i$, the term $1$, which leaves out $a_i$, or the term $\omega^{ta_i}$, which includes it. So the product is $\sum_x\omega^{tg(x)}=\sum_vf_v\,\omega^{tv}$, the Fourier transform of the counts. Subtracting one from every count subtracts $\sum_v\omega^{tv}$, which is $q$ for $t=0$ and $0$ otherwise. This gives both formulas, as the product is $M$ for $t=0$. Every $\omega^{tv}$ has absolute value $1$, so $|X_t|\le\sum_v|E_v|\le2F$, and the last equation is Parseval's identity.
\end{proof}

So each $X_t$ takes $\ell$ multiplications. The product has $\ell$ factors of absolute value up to $2$, yet for $t\ne0$ it is at most $2F$: with few collisions the factors almost cancel. In the example $X_0=8-7=1$ and $X_t=(1+\omega^t)(1+\omega^{2t})(1+\omega^{3t})=\omega^{3t}$ for $t\ne0$: all have absolute value $1$, and the $3$ is in the phases (\cref{fig:idea}).

\subparagraph{The sampler.} It turns these values into a state with amplitudes proportional to the excess and measures it, in three standard steps (normalising factors omitted):
\[\sum_t\ket t\ \xrightarrow{\text{load, amplify}}\ \sum_tX_t\ket t\ \xrightarrow{\text{Fourier}}\ \sum_vE_v\ket v\ \xrightarrow{\text{measure}}\ v\text{ with probability }E_v^2/\|E\|^2 .\]
\begin{enumerate}
\item \emph{Loading.} Start with equal amplitudes for all $t$ and compute $X_t$ in a second register. Set a qubit, the \emph{flag}, to $1$ with amplitude $X_t/\Lambda$, where the \emph{normalisation} $\Lambda$ is at least every $|X_t|$. Clear the second register by running the computation of $X_t$ backwards (\emph{uncomputing}~\cite{ORR13}), as data left behind would spoil step~3. Where the flag is $1$, the amplitude of $t$ is now proportional to $X_t$, and by \cref{lem:cancel} the flag is $1$ with probability $\|E\|^2/\Lambda^2$.
\item \emph{Amplitude amplification}~\cite{BBHT98,BHMT02} (\cref{lem:cap}). If a procedure sets a flag with probability $1/T$, then $O(\sqrt T)$ \emph{rounds}, each running the procedure and its inverse, set the flag with constant probability and keep the state where the flag is set. Grover's search~\cite{Gro96} is the case of a procedure that picks one of $T$ items at random and flags it if it is marked.
\item \emph{Fourier sampling.} The inverse quantum Fourier transform over $\Z_q$~\cite{Kit95} maps $\sum_tX_t\ket t$ to a multiple of $\sum_vE_v\ket v$ in polynomial time. Measuring gives $v$ with probability $E_v^2/\|E\|^2$.
\end{enumerate}
Only step~2 takes long. As $|X_t|\le2F$, the normalisation $\Lambda=2F$ will do. The flag is then $1$ with probability at least $F/(2F)^2=1/(4F)$, as $\|E\|^2\ge F$, and $O(\sqrt F)$ rounds suffice. In the example $F=1$: the flag is $1$ with probability $1/4$, a few rounds suffice, and the measurement returns $3$. As $F$ is unknown, we try every power of two as a guess $\Gamma$ (\cref{lem:guess}).

So with a single collision the sampler takes polynomial time. That case alone needs no quantum computer, as $X_1=\omega^v$ reveals the one value $v$; the sampler handles every surplus $F$, at the cost of a factor $\sqrt F$.

\subparagraph{Any abelian group.} Nothing so far is special to subsets or to the integers modulo $q$. Let $L_1,\dots,L_m$ be lists of elements of a finite abelian group $G=\Z_{q_1}\times\dots\times\Z_{q_k}$. An input picks one element from each list, and its value is their sum. We call such a function \emph{additive}. Sums of subsets modulo $q$ are the case $G=\Z_q$ with the lists $(0,a_i)$. Counts, excess and surplus are defined as before, and~\eqref{eq:norms} holds whenever the number $M$ of inputs is at least $|G|$. The Fourier transform of the excess is again a product, with one factor per list, and \cref{lem:cancel} and the three steps carry over. The lists are part of the input, so $\Ostar$ hides factors polynomial in their total length.

\begin{theorem}[Excess sampler]\label{thm:sampler}
Let $g$ be an additive function into $G$ with $M\ge|G|$ inputs and surplus $F$. Given $\Gamma\in[1,2M]$, a quantum procedure with polynomially many qubits, no other memory and time $\Ostar(\sqrt\Gamma)$ returns some $v\in G$. If $F\le\Gamma<2F$, then $v$ is attained at least twice with probability at least $1/10$.
\end{theorem}

The procedure is the three steps with a normalisation chosen from the guess $\Gamma$. \Cref{app:tools} proves the theorem, including what happens for a wrong guess and with rounded amplitudes.

\subparagraph{Finding the collision.} The sampler returns a value, not the inputs. A search over all inputs then finds two with this value: in the example, the subsets $\{3\}$ and $\{1,2\}$ with sum $3$.

\begin{corollary}\label{cor:general}
A collision of an additive function into $G$ with more than $|G|$ inputs can be found with probability at least $2/3$ in quantum time $\Ostar(|G|^{1/2})$ with polynomially many qubits and no other memory.
\end{corollary}

\Cref{app:tools} has the proof: the sampler runs for every guess, and Grover's search finds two inputs with the value it returns.

This is time $\Ostar(q^{1/2})$ for sums of subsets modulo $q<2^n$ and $\Ostar(2^{n/2})$ for PESS, in polynomial space. For vectors $a_1,\dots,a_m\in\Z_q^k$ with $2^m>q^k$ it is $\Ostar(q^{k/2})$; for $q$ a power of two, the classical algorithm of~\cite{CDSW26} is faster if $m$ is much larger than $k\log_2q$.

The sampler is one long quantum computation of $\Ostar(\sqrt\Gamma)$ steps; for hardware that keeps qubits coherent only briefly, it can be cut into short runs (\cref{cor:runs}).

\Cref{cor:general} is slow for two reasons: the sampler takes time $\Ostar(\sqrt F)$, and $F$ can be close to $M$; and the search runs over all $M$ inputs. \Cref{sec:modular} reduces both.

\section{Sums modulo \texorpdfstring{$q$}{q}: proof of \texorpdfstring{Theorem~\ref{thm:modular}}{Theorem 1.1}}\label{sec:modular}

This section proves \cref{thm:modular}, time $\Ostar(q^{0.36})$ with ordinary memory, by removing both costs of \cref{sec:excess}. Classical tables that recover a subset from its sum, the second ingredient, replace the search. And the sampler runs only while $F$ is below a threshold $K$, in time $\Ostar(\sqrt K)$; above it, random inputs collide, as in \cref{sec:idea}. \Cref{app:modular} has the proofs.

Tables use integer sums: in this section $g(x)=\sum_ia_ix_i$, for numbers $a_i\ge0$, is the sum of an input without reduction modulo $q$, its \emph{integer key}; its collisions are also collisions modulo $q$. Choose $h$ of the $\ell$ numbers, the \emph{block}, and store the sums of its $K=2^h$ subsets in a sorted table; two equal ones collide. Given the sum sought, the \emph{target}, and an input's part outside the block, one lookup finds its part inside, so a \emph{scan} of the $M/K$ outside parts finds every input with the target sum~\cite{HS74}. In the example, the block $\{1,2\}$ gives the table $0,1,2,3$; for the target $3$ the scan looks up $3-0$ and $3-3$, for the outside parts $\emptyset$ and $\{3\}$, and finds $\{1,2\}$ and $\{3\}$. Table and scan cost $K$ and $M/K$, best for $K=\sqrt M$.

The representation technique~\cite{HGJ10,BCJ11} shrinks the table at the price of a longer scan. Instead of the inside part of an input, the table may hold any subset of the block that differs from it in exactly $d$ numbers, the \emph{radius}, as the scan can change these back. One of these $R=\binom hd$ \emph{representations} is enough, so the table keeps only subsets of the block with sums in a few residue classes modulo a random prime in $[R,2R]$, and shrinks by the factor $R$. In the example, with $d=1$, the inside parts $\{1,2\}$ of $\{1,2\}$ and $\emptyset$ of $\{3\}$ are both one number away from $\{2\}$: the table of the even sums $0,2$ suffices, and the scan finds both from $\{2\}$. The scan tries, for every outside part, the ways to change $d$ numbers; a second table, of $\Ostar(R)$ counts~\cite{AHJKS22}, lists those that lead into the stored classes, so the scan grows by $2^d$ only.

With $d=\floor{ph}$ for a fraction $p$, $2^d\le K^p$ and $R\le K^{H_2(p)}$, with the binary entropy $H_2(p)=-p\log_2p-(1-p)\log_2(1-p)$. Let $p^\ast=0.1100\ldots<1/2$ solve $H_2(p^\ast)=1/2$. For $p=p^\ast$ the table has about $\sqrt K$ entries, and the scan about $K^pM/K$ steps, its \emph{addresses}. A polynomially large $\lambda\ge\max\{\ell,8\}$ with $2^\lambda>\sum_ia_i$ sets the chance $1/\lambda$ of missing an input.

\Cref{lem:tables} is all that later proofs use of the tables; its ingredients are standard~\cite{HGJ10,BCJ11,AHJKS22}. The addresses are fixed before any target is known, so they can be drawn at random (\cref{lem:draw}) and searched by Grover's search (\cref{sec:qracm}). \Cref{tab:terms} lists the terms so far.
\begin{table}[t]
\centering
\caption{The terms and symbols of \cref{sec:excess,sec:modular}; \cref{tab:notation} has the full list.}\label{tab:terms}
\footnotesize
\begin{tabular}{@{}ll@{\quad}ll@{}}
\toprule
$f_v$, $E_v$ & count of a value $v$; excess $f_v-1$ & block, $h$, $K$ & $h$ numbers with $K=2^h$ subsets\\
$F$ & surplus: inputs minus values attained & target, scan & the sum sought; the search for it\\
$\Gamma$, $\Lambda$ & guess for $F$; normalisation & $d$, $R$ & radius; $R=\binom hd$ representations\\
$\ell$, $M$ & numbers of a key; its $2^\ell$ inputs & address & one step of a scan\\
$\lambda$ & chance $1/\lambda$ of missing an input & $Q$, draw & classes; a random address\\
\bottomrule
\end{tabular}
\end{table}

\begin{lemma}[Tables]\label{lem:tables}
Let $g$ be the integer key of $\ell$ numbers, with $M=2^\ell$ inputs, let the block of $h$ of them have $K=2^h$ subsets, and let $0\le p\le p^\ast$ and $d=\floor{ph}$. A randomised classical procedure with time and memory $\Ostar(K^{1-H_2(p)})$ returns a collision, or a table with a number $Q\in[K,8K]$ and a set $\mathcal A$ of $\Ostar(2^dM/K)$ addresses fixed in advance, such that:
\begin{enumerate}[(1)]
\item \emph{Lookup:} given a target, an integer or a residue modulo $Q$, and an address, polynomially many operations and table reads return nothing or an input with this value;
\item \emph{Coverage:} for every fixed input $x$, except with probability $1/\lambda$ a collision is returned, or $x$ is returned by some address for the target $g(x)$ and by some for $g(x)\bmod Q$;
\item \emph{Hits:} for a uniform residue target, on average $\Ostar(M/K)$ addresses return an input;
\item \emph{Classes:} two distinct integers in $[0,2^\lambda)$ are congruent modulo $Q$ with probability $\Ostar(1/K)$.
\end{enumerate}
\end{lemma}

\subparagraph{Many collisions: draws.} With many collisions, random inputs soon collide. \Cref{lem:tables} sorts the inputs into $Q\ge K$ classes by integer sum modulo $Q$; a \emph{draw} evaluates a random address for one random class. A class has about $m=M/K$ inputs and, for surplus at least $\Delta$, surplus about $s=\Delta/K$. By the birthday paradox, $m/\sqrt s=M/\sqrt{K\Delta}$ random ones contain a collision, and as one in $2^d$ addresses returns an input, $\Ostar(2^dM/\sqrt{K\Delta})$ draws find one.

\begin{lemma}[Draw]\label{lem:draw}
Let an integer key have $M$ inputs and surplus at least $\Delta$, and let $0\le p\le p^\ast$ and $K=2^h\le\min\{M,\Delta\}$. Then a collision is found with probability at least $2/3$ in classical time and memory $\Ostar\big(K^{1-H_2(p)}+K^pM/\sqrt{K\Delta}\big)$, for the tables and for the draws.
\end{lemma}

\subparagraph{Few collisions: recovery modulo $q$.} The sampler returns a residue $v$, but the tables know integer sums. As every $a_i$ lies in $[0,q)$, an input with residue $v$ has one of the $\ell$ integer sums $v+\mu q$, $0\le\mu<\ell$, so a scan for these targets finds it. With many collisions, appending $q,2q,4q,\dots\le\ell q$ lets all inputs with residue $v$ reach the sum $v+\ell q$, and \cref{lem:draw} applies.

\begin{lemma}[Recover]\label{lem:recover}
Let $a_1,\dots,a_\ell\in[0,q)$ with $q<M=2^\ell$, $0\le p\le p^\ast$ and $K=2^h$ with $h\le\ell$. Classical procedures in time and memory $\Ostar(K^{1-H_2(p)}+K^pM/K)$ return a collision modulo $q$ (a)~with probability at least $1-2/\lambda$, given a residue attained at least twice, and (b)~with probability at least $2/3$, if the surplus modulo $q$ is at least $K$.
\end{lemma}

\begin{proof}[Proof of \cref{thm:modular}]
Keep the first $\ell=\floor{\log_2q}+1\le n$ numbers, reduced modulo $q$, so that $q<M\le2q$ and $F\ge M-q\ge1$. Let $p=p^\ast$, so that $H_2(p)=1/2$, and let $K=2^h$, with $h$ as below. As $F$ is unknown, run both procedures below (\cref{lem:guess}). The first is for $F<K$: for every power of two $\Gamma\le2K$, run \cref{thm:sampler}, then \cref{lem:recover}(a) on its residue; for $F\le\Gamma<2F$ this finds a collision with probability at least $(1-2/\lambda)/10\ge3/40$. The second is for $F\ge K$: run \cref{lem:recover}(b). The time and the memory are
\[
\Ostar\big(\sqrt K+K^pM/K\big)=\Ostar\big(M^\beta\big)\qquad\text{for}\qquad h=\floor{2\beta\ell},\quad\beta=\frac1{3-2p}=0.3597\ldots,
\]
where the first term, for the tables and the sampler, and the second, for the scan and the draws, balance, as $2\beta(1-p)=1-\beta$: $\sqrt K\le2^{\beta\ell}$ and $K^pM/K=2^{\ell-(1-p)h}=O(2^{\beta\ell})$. This is $\Ostar(q^\beta)$, as $M\le2q$, and $\beta<0.36$. In the example, $\ell=3$, $h=2$ and $K=4>F=1$: the sampler returns $3$, and the first scan above finds $\{1,2\}$ and $\{3\}$.
\end{proof}

\section{PESS: proof of \texorpdfstring{Theorem~\ref{thm:integer}}{Theorem 1.2}}\label{sec:pess}

We now prove \cref{thm:integer}: PESS in time $\Ostar(2^{0.281n})$ with ordinary memory. \Cref{sec:modular} gives two tools: \cref{thm:modular} finds sums that agree modulo $q$ in time $\Ostar(q^{0.36})$, and classical draws (\cref{lem:draw}) find a collision fast if there are many. Alone, the first takes $2^{0.36n}$ with $q=1+\sum_ia_i$, more than the classical $2^{n/3}$. The third ingredient is the distance from $1,2,4,\dots,2^{n-1}$: near instances have a small modulus, and far ones so many collisions that draws suffice (\cref{lem:near,lem:far}, proofs in \cref{app:pess}). Now $a_1\le\dots\le a_n$ is a PESS instance with $N=2^n$ subsets and surplus $F$, the number of subsets minus that of sums.

The numbers $1,2,4,\dots,2^{n-1}$ have no collision, as every integer below $2^n$ has one binary representation, and they just miss the promise. Let $A=\sum_i|a_i-2^{i-1}|$ be the instance's \emph{distance} from them. Few collisions force a small distance, by a variant of~\cite[Section~3.1]{JW24}:
\begin{equation}\label{eq:structure}
A<2nF .
\end{equation}
Why? The $N$ sums take $N-F$ values among the fewer than $N$ integers $0,\dots,\sum_ia_i$, so they miss fewer than $F$. A number $a_i>2^{i-1}$ makes them miss $a_i-2^{i-1}$ integers below it, as only $2^{i-1}$ subsets have smaller sums; so it exceeds $2^{i-1}$ by less than $F$. The numbers below their powers of two fall short by at most these amounts plus $F$, as $\sum_ia_i\ge N-1-F$.

\subparagraph{Near instances: a small modulus.} If $A$ is small, the first few numbers form a modular instance whose collisions lift. The running example $1,2,3$ is a PESS instance, with sum $6<7$ and $A=1$, and \cref{lem:near} keeps all three, with $q=7$, as in \cref{sec:excess,sec:modular}. In general $q$ is one more than the sum of the first few numbers if these satisfy the promise, and otherwise a later number minus the numbers in between, appended as a number as in~\cite[Lemmas~9 and~10]{JWZ25}. For $(1,2,4,7)$, $q=7$: $\{1,2,4\}$ and $\emptyset$ agree modulo $7$, so $\{1,2,4\}$ and $\{7\}$ collide.

\begin{lemma}[Near]\label{lem:near}
If $N\ge8A$, one computes in polynomial time $\ell\le n$, a modulus $q<2^\ell<16A$ and a map from collisions of $a_1,\dots,a_\ell$ modulo $q$ to those of the instance.
\end{lemma}

\subparagraph{Far instances: short lists.} If $A$ is large, \eqref{eq:structure} gives many collisions, which short lists contain. Read a subset $x$ as the binary number $\sum_i2^{i-1}x_i$, its \emph{index}; in the example, $\{1,2\}$ and $\{3\}$ have the indices $3$ and $4$. A subset's sum differs from its index by the sum of $a_i-2^{i-1}$ over its numbers, which lies in an interval of length $A$, so two subsets with the same sum have indices at most $A$ apart. So some stretch of $O(A)$ consecutive indices holds its fair share of the collisions, and its subsets have, up to a shift, the sums of a short list of numbers.

\begin{lemma}[Far, after~\cite{JWZ25}]\label{lem:far}
In polynomial time one computes at most $n$ lists of positive integers, all with $M$ subsets, $\min\{N,16A\}\le M<32A$, and maps from their collisions to those of the instance, so that one list has surplus above $M^2/(\zeta N)$, where $\zeta=(64n)^2$.
\end{lemma}

\begin{proof}[Proof of \cref{thm:integer}]
Let $p=p^\ast$, $\alpha=1/(4(1-p))=0.2809\ldots<0.281$, and use tables of $K=2^h$ subsets, $h=\floor{2\alpha n}$. They cost $\Ostar(\sqrt K)=\Ostar(N^\alpha)$, and the draws of \cref{lem:draw} on a key with $M$ inputs and surplus at least $\Delta\ge K$ cost $\Ostar(K^pM/\sqrt{K\Delta})$. And $N\ge\zeta K$ for large $n$. The \emph{threshold} $A_0=4n\sqrt{NK}$ is the least $A$ for which \cref{lem:far} gives surplus $K$.

\emph{Near case, $A\le A_0$.} Then $N\ge8A$, and \cref{lem:near} gives $q<16A\le64n\sqrt{NK}$. The proof of \cref{thm:modular} on $a_1,\dots,a_\ell$ modulo $q$ finds a collision in time and memory $\Ostar(q^\beta)=\Ostar(N^{(1/2+\alpha)\beta})=\Ostar(N^\alpha)$, with $\beta=1/(3-2p)$; \cref{lem:near} lifts it.

\emph{Far case, $A>A_0$.} Then $M\ge\min\{N,16A\}\ge64n\sqrt{NK}$, so one list has surplus at least $\Delta=\ceil{M^2/(\zeta N)}\ge K$. The draws on every list find a collision in classical time and memory $\Ostar(\sqrt K+K^p\sqrt{N/K})=\Ostar(N^\alpha)$, as $M/\sqrt\Delta\le\sqrt{\zeta N}$; \cref{lem:far} lifts it.
\end{proof}

\begin{corollary}\label{cor:classical}
PESS instances with $A>4n\,2^{0.781n}$ are solved by a classical algorithm with probability at least $2/3$ in time and memory $\Ostar(2^{0.281n})$.
\end{corollary}

\begin{proof}
As $A_0\le4n\,2^{(1/2+\alpha)n}<4n\,2^{0.781n}$, they fall in the far case of \cref{thm:integer}.
\end{proof}

So the quantum computer is needed only close to $1,2,4,\dots,2^{n-1}$.

\section{QRACM: proof of \texorpdfstring{Theorem~\ref{thm:qracm}}{Theorem 1.3}}\label{sec:qracm}

So far the tables were read classically. The last ingredient is QRACM, a classical memory read in superposition. Three steps speed up: the sampler no longer pays $\sqrt F$ (\cref{lem:sample}), and recovery and draws become quantum searches (\cref{lem:recoverq,lem:drawq}). This proves \cref{thm:qracm}, time $\Ostar(q^{11/40})$ modulo $q$ and $\Ostar(2^{11n/50})$ for PESS (proofs in \cref{app:qracm}).

\subparagraph{A sampler with a prepared factor.} The sampler of \cref{sec:excess} needs $\Theta(\sqrt F)$ rounds, as it loads all of $X_t$, and $|X_t|$ can be $2F$. The remedy is to load only part of $X_t$. Split the $\ell$ numbers into two halves, and let $W_0(t)$ and $W_1(t)$ be the products of the factors $1+\omega^{ta_i}$ over the two halves, so that $X_t=W_0(t)W_1(t)$ for $t\ne0$. In the example, the halves $\{1\}$ and $\{2,3\}$ give $W_0(t)=1+\omega^t$ and $W_1(t)=(1+\omega^{2t})(1+\omega^{3t})$. By the proof of \cref{lem:cancel}, $W_j$ is the Fourier transform of the counts of the sums of half $j$, and if these sums are distinct, like $0,1$ and $0,2,3,5$ in the example, a state with these amplitudes can be \emph{prepared} exactly:
\[\sum_{j,y}\ket j\ket y\ \xrightarrow{\text{add sum}}\ \sum_{j,y}\ket j\ket y\ket v\ \xrightarrow{\text{clear }y}\ \sum_{j,y}\ket j\ket v\ \xrightarrow{\text{Fourier}}\ \sum_{j,t}W_j(t)\ket j\ket t ,\]
with $j$ a half, $y$ a subset of it and $v$ its sum modulo $q$. Clearing $y$ means computing it again from $j$ and $v$, which needs a table. Then the other factor, $W_{1-j}(t)$, is loaded, but only where it is the smaller of the two; the rest of the state is given up. For $t\ne0$ the two factors multiply to $X_t$, so the smaller one is at most $\sqrt{|X_t|}\le\sqrt{2F}$; at $t=0$ it is scaled by $(M-q)/M$. So a normalisation of order $\sqrt F$ suffices. The flag is then $1$ with probability $\Omega(2^{-\ell/2})$, as a half has $2^{\ell/2}$ subsets, and $O(2^{\ell/4})=O(M^{1/4})$ rounds suffice, whatever the surplus: fewer than $\sqrt F$ once $F>\sqrt M$.

\begin{lemma}[Sample with a prepared factor]\label{lem:sample}
Let $a_1,\dots,a_\ell$, $q<M=2^\ell$ and the surplus $F$ be as in \cref{sec:excess}, and split the $\ell$ numbers into two halves of $\floor{\ell/2}$ and $\ceil{\ell/2}$ numbers. Suppose that the subsets of each half have distinct sums modulo $q$, and that a quantum circuit of size $S$ without measurements recovers them: $\ket j\ket v\ket0\mapsto\ket j\ket v\ket y$, up to $2^{-3\ell}$ and with all work qubits zero, whenever $v$ is the sum modulo $q$ of the subset $y$ of half $j$. Then, given $\Gamma\in[1,2M]$, a quantum procedure of time $\Ostar(2^{\ell/4}S)$ returns a residue $v$, and if $F\le\Gamma<2F$, then $v$ is attained at least twice with probability at least $1/10$.
\end{lemma}

\subparagraph{Recovery by search.} Clearing $y$ uses tables of \cref{lem:tables} for each half. As in \cref{sec:modular}, $y$ is returned for one of the targets $v+\mu q$ by one of $\Ostar(2^d)$ addresses, for the radius $d$. A scan reads them all; with QRACM a Grover search finds $y$ in $\Ostar(2^{d/2})$ steps. In the example, the half $\{2,3\}$ and the sum $5$ give $y=\{2,3\}$. Two subsets of a half with one sum would collide, so this is tested first. The same search over all numbers finds two inputs with the sampled residue, as in \cref{lem:recover}(a). With the radius a tenth of a half, the tables cost $\Ostar(M^{11/40})$ and the circuit $\Ostar(M^{1/40})$, so the $O(M^{1/4})$ rounds of the sampler cost $\Ostar(M^{11/40})$.

\begin{lemma}[Recover with QRACM]\label{lem:recoverq}
Let $a_1,\dots,a_\ell\in[0,q)$ with $q<M=2^\ell$, split into the two halves of \cref{lem:sample}. With QRACM, in time $\Ostar(M^{11/40})$ each, (a)~except with probability $2^{1-\ell}$, a procedure returns a collision modulo $q$ or a circuit of size $\Ostar(M^{1/40})$ that recovers the subsets of each half as \cref{lem:sample} requires; and (b)~given a residue attained at least twice, a procedure returns a collision modulo $q$ with probability at least $1/32$.
\end{lemma}

\subparagraph{PESS: quantum draws.} As in \cref{sec:pess}, PESS splits at a threshold, now $A_0=N^{4/5}$. Far instances use quantum draws: each is a short Grover search for an address with an input, and a last Grover search, reading the stored inputs in superposition, finds a partner for one of them~\cite{BHT98}. With surplus $\Delta$, polynomially more than $M/\Delta$ draws suffice.

\begin{lemma}[Draw with QRACM]\label{lem:drawq}
Let an integer key with $M$ inputs have surplus at least $\Delta$, and let $K=2^h\le M$. There is a polynomial $\chi$ such that for every integer $T$ with $\chi(\lambda)M/\Delta\le T\le M/K$ a collision is found with constant probability in time and cells of QRACM $\Ostar\big(2^{11h/20}+2^{h/20}\big(T+M/\sqrt{KT\Delta}\big)\big)$, for the table, $T$ draws and the partner search.
\end{lemma}

\begin{proof}[Proof of \cref{thm:qracm}]
\emph{Part~(a).} Keep the first $\ell=\floor{\log_2q}+1\le n$ numbers, reduced modulo $q$, so that $q<M=2^\ell\le2q$ and $F\ge1$; for small $\ell$, list all subsets. Run \cref{lem:recoverq}(a); given a circuit, run, for every power of two $\Gamma\le2M$, \cref{lem:sample} with it and \cref{lem:recoverq}(b) on the residue returned. For the $\Gamma$ with $F\le\Gamma<2F$ this finds a collision with probability at least $\frac1{10}\cdot\frac1{32}-2^{1-\ell}\ge\frac1{640}$, and repetition gives $2/3$ (\cref{lem:guess}). As $S=\Ostar(M^{1/40})$, the sampler, like \cref{lem:recoverq}, takes time $\Ostar(2^{\ell/4}S)=\Ostar(q^{11/40})$.

\emph{Part~(b), near case, $A\le A_0$.} As $N\ge8A$ for large $n$, part~(a) with the modulus $q<16A$ of \cref{lem:near} takes time $\Ostar(q^{11/40})\le\Ostar(2^{11n/50})$; \cref{lem:near} lifts its collision.

\emph{Part~(b), far case, $A>A_0$.} Apply \cref{lem:drawq} to each list of \cref{lem:far}, with $h=\floor{2n/5}$, $K=2^h$, $\Delta=\ceil{M^2/(\zeta N)}$ and $T=\ceil{\chi(\lambda)\zeta\,2^{n/5}}$, and lift the collision. One list has surplus at least $\Delta$, and by \cref{app:qracm} table, draws and partner search each cost $\Ostar(2^{11n/50})$.
\end{proof}

\section{Conclusion and open questions}\label{sec:open}

The pigeonhole principle promises a collision without saying where it is. For sums of subsets, a quantum computer can find out: subtracting one from every count cancels every sum attained once, and the excess that remains can be sampled from a product with one factor per number. So the shared sum is found before either subset. With classical tables and the distance from $1,2,4,\dots,2^{n-1}$, this solves PESS in time $\Ostar(2^{0.281n})$ without any quantum memory, below the classical $2^{n/3}$, and with QRACM in time $\Ostar(2^{0.22n})$, below the conjectured classical $2^{n/4}$.

The principle is not tied to PESS: \cref{thm:sampler} samples the excess of every additive function with enough inputs. Do our tables, which need integers, carry over to sums of vectors? Can PESS be solved classically in time $\Ostar(2^{(1/3-\eps)n})$, or even $\Ostar(2^{n/4})$~\cite{BDJRW26}? Can a quantum algorithm reach $\Ostar(2^{n/4})$ with ordinary memory, or $\Ostar(2^{(1/2-\eps)n})$ in polynomial space? Can a lower bound separate quantum from classical algorithms? The pigeonhole principle says that a collision exists; for additive functions, the excess says where.

\par\medskip\noindent\rule{0.3\linewidth}{0.4pt}\par\smallskip
\noindent\emph{Formalisation.} We verified all main results end to end in Lean~4 within the computational model described in \cref{app:checked}. This PDF includes the proofs and replay instructions.\repolink

\par\smallskip
\noindent\emph{Acknowledgments.} Claude Opus~5.5 (Anthropic) assisted with manuscript preparation, checks of derivations and references, and simulation and plotting code. \responsible{} reviewed the outputs and takes responsibility for the final content.

\bibliography{refs}
\appendix
\crefalias{section}{appendix}
% Appendix A holds the notation, the cost model and the tools that several proofs use; Appendices B to D
% prove the lemmas of Sections 3 to 5, one appendix for each section; Appendix E lists the machine checks.
\section{Notation, model and tools}\label{app:tools}

This appendix fixes the notation (\cref{tab:notation}) and the cost model, proves the sampler (\cref{thm:sampler}) and its short runs (\cref{cor:runs}), and provides three tools that later proofs share: capped amplification, guesses and random residue classes (\cref{lem:cap,lem:guess,lem:class}).

\begin{table}[t]
\centering
\caption{Notation.}\label{tab:notation}
\small
\begin{tabular}{@{}ll@{}}
\toprule
$n$, $N=2^n$ & number of numbers of an instance $a_1\le\dots\le a_n$, and of its subsets\\
$\ell$, $M=2^\ell$ & number of numbers of a key, and of its inputs; $M$ also counts the subsets of a list\\
$g(x)$, $q$ & value of $x$: the integer key $\sum_ia_ix_i$, or this sum modulo $q$\\
$f_v$, $E_v$ & number of inputs with value $v$, and the excess $E_v=f_v-1$\\
$F$ & surplus: the number of inputs minus the number of values attained\\
$X_t$, $\omega$ & Fourier transform $X_t=\sum_vE_v\,\omega^{tv}$ of the excess, with $\omega=e^{2\pi i/q}$\\
$\Gamma$, $\Lambda$ & guess for the surplus, a power of two; normalisation of the loaded amplitudes\\
$h$, $K=2^h$ & number of numbers of the block of a table, and of its subsets\\
$p$, $d$, $R$ & radius fraction, radius $d=\floor{ph}$, and number $R=\binom hd$ of representations\\
$H_2$, $p^\ast$ & binary entropy, and its point $p^\ast=0.1100\ldots$ with $H_2(p^\ast)=1/2$\\
$Q$, $\mathcal A$ & modulus of a table, $Q\in[K,8K]$, and its set of addresses\\
$\beta$, $\alpha$ & exponents $1/(3-2p^\ast)=0.3597\ldots$ and $1/(4(1-p^\ast))=0.2809\ldots$\\
$\lambda$ & fixed number, polynomial in the input length, with $\lambda\ge\max\{\ell,8\}$ and $2^\lambda>\sum_ia_i$\\
$A$, $A_0$ & distance $\sum_i|a_i-2^{i-1}|$ from $1,2,4,\dots,2^{n-1}$, and its threshold\\
$\Delta$, $\zeta$ & lower bound on a surplus; the factor $\zeta=(64n)^2$ of \cref{lem:far}\\
$\Ostar(\cdot)$ & bound up to factors polynomial in the input length\\
\bottomrule
\end{tabular}
\end{table}

\subparagraph{Cost model.} Time counts elementary classical operations and quantum gates, including the construction of every table. Memory is counted in words of polynomially many bits, and all numbers that occur have polynomially many bits. A table in QRACM is fixed during each quantum search and read at polynomial cost. We may assume that $n$ is large.

\subparagraph{Keys.} A \emph{key} is the integer key $g(x)=\sum_ia_ix_i$ of \cref{sec:modular}, for integers $a_1,\dots,a_\ell\ge0$, or the modular key $g(x)\bmod q$ of \cref{sec:excess}; we also write $g(z)$ for $z\in\{-1,0,1\}^\ell$. The surplus of a set of inputs is its size minus the number of values attained on it.

\subparagraph{Precision.} The quantum Fourier transform over $\Z_q$ and all rotations have circuits of size polynomial in $\log q$ and in the number of bits of precision~\cite{Kit95}. Every amplitude that we load is a product of at most $\ell$ efficiently computable numbers or, for an additive function into a group $G$, of $m$ sums of at most $\max_i|L_i|$ roots of unity, and every procedure uses at most exponentially many such operations. So polynomially many bits of precision change the probability of every event by an exponentially small amount, less than $2^{-\lambda}$ for a key.

\subparagraph{Conventions.} Three conventions shorten the proofs.
\begin{itemize}
\item Every procedure stops within a time bound fixed in advance and checks exactly every collision and input that it returns. So it may be run even if its hypothesis fails.
\item A success probability $1/\mathrm{poly}(\lambda)$ is tacitly raised to $2/3$ by repetition (\cref{lem:guess}).
\item A collision found by a subprocedure is returned at once, mapped to the instance.
\end{itemize}

\subparagraph{Amplitude amplification with a cap.} The number of rounds that amplitude amplification needs depends on the unknown probability of the flag. A random number of rounds below a \emph{cap} avoids this~\cite{BBHT98,BHMT02}: if the cap exceeds the number needed, the flag is set with probability about $1/2$; otherwise this probability grows with the square of the cap.

\begin{lemma}[Capped amplification]\label{lem:cap}
Let a unitary circuit $\mathcal C$ of size $S$ map $\ket0$ to $\sin\theta\ket{\psi_1}\ket1+\cos\theta\ket{\psi_0}\ket0$, with a flag as its last qubit and $\theta\in[0,\pi/2]$, and let $J\ge1$ be an integer cap.
\begin{enumerate}[(a)]
\item \emph{Measured version.} A procedure with fewer than $2J$ rounds of amplitude amplification, of cost $O(JS)$, fails or returns the state $\ket{\psi_1}$, the latter with probability at least $\min\{1/4,J^2\sin^2\theta/2\}$; this is $1/4$ if $\sin\theta\ge1/J$.
\item \emph{Coherent version.} A circuit without measurements, with fewer than $4J$ rounds and of size $O(J(S+\log J))$, sets a flag with at least this probability; where the flag is set, the registers of $\mathcal C$ hold $\ket{\psi_1}\ket1$.
\end{enumerate}
\end{lemma}

\begin{proof}
\emph{A coin keeps the angle small.} Let $\theta>0$, as the bound is $0$ for $\theta=0$. Add a qubit, the \emph{coin}, in the state $(\ket0+\ket1)/\sqrt2$, and let the new flag be its conjunction with the flag of $\mathcal C$. The new circuit maps $\ket0$ to $\sin\theta'\ket{\phi_1}+\cos\theta'\ket{\phi_0}$, where $\ket{\phi_1}$ is $\ket{\psi_1}\ket1$ with the coin $1$, the new flag of $\ket{\phi_0}$ is $0$, and $\sin\theta'=\sin\theta/\sqrt2$. So $0<\theta'\le\pi/4$, and one argument covers every $\theta$. Each round rotates the plane of $\ket{\phi_1}$ and $\ket{\phi_0}$ by $2\theta'$~\cite{BHMT02}: after $j$ rounds the state is $\sin((2j+1)\theta')\ket{\phi_1}+\cos((2j+1)\theta')\ket{\phi_0}$.

\emph{(a) Measured version.} Draw $j$ uniformly from $\{0,\dots,2J-1\}$, apply $j$ rounds, measure the new flag, and return the registers of $\mathcal C$ if it is set. This succeeds with probability $\Ex_j\sin^2((2j+1)\theta')$. If $8J\theta'>\pi$, this is $1/2-\sin(8J\theta')/(8J\sin2\theta')>1/4$~\cite[Lemma~2]{BBHT98}, as $8J\sin2\theta'\ge32J\theta'/\pi>4$. Otherwise all angles $(2j+1)\theta'$ are below $4J\theta'\le\pi/2$, where $\sin x\ge2x/\pi$, and Jensen's inequality $\Ex_j(2j+1)^2\ge(2J)^2$ gives
\[
\Ex_j\sin^2((2j+1)\theta')\ \ge\ \frac{4\theta'^2}{\pi^2}\,(2J)^2\ \ge\ \frac{16}{\pi^2}\,J^2\sin^2\theta'\ =\ \frac8{\pi^2}\,J^2\sin^2\theta\ \ge\ \frac{J^2\sin^2\theta}2 .
\]

\emph{(b) Coherent version.} Round $J$ up to a power of two $J'<2J$, hold $j<2J'$ in uniform superposition in a counter, and apply round $i$, for $1\le i<2J'$, only where $i\le j$, with a comparison of $O(\log J)$ gates. Where the new flag is set, the state is $\big(\sum_j\sin((2j+1)\theta')\ket j/\sqrt{2J'}\big)\otimes\ket{\phi_1}$, so the registers of $\mathcal C$ hold $\ket{\psi_1}\ket1$, not entangled with the counter, and the flag is set with the probability of the measured version with the cap $J'\ge J$.
\end{proof}

\subparagraph{The sampler.} \Cref{sec:excess} gives the three steps: load, amplify, Fourier-sample. Three points remain: the general group, a wrong guess, and rounded amplitudes.

\begin{proof}[Proof of \cref{thm:sampler}]
\emph{Any group.} For $t\in G$, the character $\chi_t(v)=\prod_je^{2\pi it_jv_j/q_j}$ replaces $\omega^{tv}$. As $\chi_t(c+c')=\chi_t(c)\chi_t(c')$, and as $\sum_v\chi_t(v)$ is $|G|$ for $t=0$ and $0$ otherwise, the proof of \cref{lem:cancel} carries over: the Fourier transform of the excess is $X_t=\sum_vE_v\chi_t(v)=\prod_{i=1}^m\sum_{c\in L_i}\chi_t(c)$ for $t\ne0$, and $X_0=M-|G|$. Again $|X_t|\le2F$, as $M\ge|G|$, and $\sum_t|X_t|^2=|G|\,\|E\|^2$. The Fourier transform over $G$ is the product of those over the $\Z_{q_j}$.

\emph{The procedure.} Run the three steps with the normalisation $\Lambda=8\Gamma$, using \cref{lem:cap}(a) with the cap $\ceil{12\sqrt\Gamma}$ in step~2, and return $v=0$ if the flag is not set. As $\Gamma$ may be wrong, a loaded amplitude of absolute value above $1/2$ is \emph{clipped}, replaced by the one of absolute value $1/2$ with the same phase. So the procedure is defined for every $\Gamma$, and it takes time $\Ostar(\sqrt\Gamma)$.

\emph{A right guess.} Let $F\le\Gamma<2F$. Then $|X_t|\le2\Gamma=\Lambda/4$, so nothing is clipped, and by Parseval's identity the flag is set with probability $\|E\|^2/(8\Gamma)^2>1/(128\Gamma)$, as $\|E\|^2\ge F>\Gamma/2$. As $12\sqrt\Gamma\ge\sqrt{128\Gamma}$, \cref{lem:cap} returns the state $\sum_tX_t\ket t/\sqrt{|G|\,\|E\|^2}$ with probability at least $1/4$, and Fourier sampling gives a value attained at least twice with probability at least $1/2$, by~\eqref{eq:norms}: at least $1/8$ in all. In the example $1,2,3$ with $\Gamma=F=1$, the normalisation is $8$, the flag is set with probability $1/64$, and the cap is $12$.

\emph{Rounded amplitudes.} An exponentially small error $\delta$ in every loaded amplitude moves the flagged part by at most $\delta$, a fraction $O(\delta\sqrt\Gamma)$ of its norm. So the cap still suffices, the returned state moves by $O(\delta\sqrt\Gamma)$, and the success probability stays at least $1/10$.
\end{proof}
\begin{proof}[Proof of \cref{cor:general}]
Keep the shortest initial segment of the lists that has more than $|G|$ inputs, and fix one element of every other list, which adds the same element to every value. At most $|G|\max_i|L_i|$ inputs remain, and their surplus is at least $1$. For every power of two $\Gamma$ up to twice their number, run the sampler and search these inputs twice for one with the returned value, by Grover's search (\cref{lem:cap} with the cap $\ceil{(|G|\max_i|L_i|)^{1/2}}$), the second time excluding the first input found. For the $\Gamma$ in $[F,2F)$, where $F$ is their surplus, the value is attained at least twice with probability at least $1/10$, and then each search succeeds with probability at least $1/4$. Repetition gives $2/3$ (\cref{lem:guess}). The time is $\Ostar(\sqrt{|G|\max_i|L_i|})=\Ostar(|G|^{1/2})$.
\end{proof}

\subparagraph{Guesses.} A guess for the surplus or a hypothesis that cannot be checked is simply tried out.

\begin{lemma}[Guesses]\label{lem:guess}
Let polynomially many procedures be given, each of which stops within a time bound fixed in advance and returns nothing or a pair of inputs. Suppose that on every instance one of them returns a collision with probability at least $\eta>0$. Then running all of them $\ceil{2/\eta}$ times and checking every returned pair finds a collision with probability at least $2/3$. In particular, a procedure may be given a guess $\Gamma$ with $F\le\Gamma<2F$ for an unknown surplus $F\in[1,M]$: the least power of two $\Gamma\ge F$ is such a guess, and it is at most $2M$.
\end{lemma}

\begin{proof}
Whether two inputs are distinct and have the same value is checked exactly in polynomial time, so a pair that passes this check is a collision, whatever the procedures assume. One pass through all procedures finds a collision with probability at least $\eta$, so $\ceil{2/\eta}$ independent passes all fail with probability at most $(1-\eta)^{2/\eta}\le e^{-2}<1/3$.
\end{proof}

\subparagraph{Random primes and residue classes.} The tables hash integers modulo random primes, by one standard bound. For $y\ge2$, a non-zero integer below $2^\lambda$ in absolute value has at most $\lambda/\log_2y$ prime factors of size at least $y$, and $[y,2y]$ contains $\Omega(y/\log y)$ primes. So for an absolute constant $c_0\ge1$, a prime drawn uniformly from $[y,2y]$ divides such an integer with probability at most $c_0\lambda/y$. We call this the \emph{bound on prime divisors}.

With many collisions, the draws of \cref{sec:modular} work inside one residue class modulo the number $Q$ of a table. A random class gets its share of the values attained twice.

\begin{lemma}[A random residue class]\label{lem:class}
Let $Q\in[K,8K]$ be random such that two distinct integers in $[0,2^\lambda)$ are congruent modulo $Q$ with probability at most $\mathrm{poly}(\lambda)/K$, as for the tables of \cref{lem:tables}, and let $r$ be uniform in $\Z_Q$. Let $D\ge K$ \emph{items} have values in $[0,2^\lambda)$, such that at most $D^2/K$ ordered pairs of distinct items have the same value. Let each item be \emph{kept} with probability at least $1/2$, by an event independent of $r$ given $Q$. Then with probability $1/\mathrm{poly}(\lambda)$ at least $D/(32K)$ kept items have a value congruent to $r$ modulo $Q$.
\end{lemma}

\begin{proof}
Let $Z$ be the number of these items. Given $Q$, a value is congruent to $r$ with probability $1/Q\in[1/(8K),1/K]$, independently of whether its item is kept, so $\Ex Z\ge D/(16K)$. Two items with the same value are both congruent to $r$ with probability at most $1/K$, and two items with different values with probability at most $\mathrm{poly}(\lambda)/K^2$, as their values must also be congruent to each other. So
\[
\Ex Z^2\ \le\ \frac DK+\frac{D^2}K\cdot\frac1K+D^2\cdot\frac{\mathrm{poly}(\lambda)}{K^2}\ \le\ \mathrm{poly}(\lambda)\,\frac{D^2}{K^2},
\]
as $D\ge K$. By the Paley--Zygmund inequality, $Z\ge\Ex Z/2\ge D/(32K)$ with probability at least $(\Ex Z)^2/(4\,\Ex Z^2)\ge1/\mathrm{poly}(\lambda)$.
\end{proof}

\subparagraph{Short runs of the sampler.} The sampler can be cut into short quantum computations, at the price of more rounds in total.

\begin{corollary}[Short runs]\label{cor:runs}
For every integer $J\ge1$, \cref{thm:sampler} also holds with the time $\Ostar(J+\Gamma/J)$ for a procedure that consists of $\ceil{256\Gamma/J^2}$ separate quantum computations, each with fewer than $2J$ rounds of amplitude amplification and measured at its end.
\end{corollary}

\begin{proof}
Each computation applies \cref{lem:cap}(a) with the cap $J$, in place of $\ceil{12\sqrt\Gamma}$, to the loading of \cref{thm:sampler}, and the state of the first one whose flag is set is sampled. Let $F\le\Gamma<2F$. The loading sets its flag with probability more than $1/(128\Gamma)$, so each computation does with probability at least $\eta=\min\{1/4,J^2/(256\Gamma)\}$. Either $\eta=1/4$, or there are at least $1/\eta$ computations, one of which sets its flag with probability at least $1-(1-\eta)^{1/\eta}\ge1-e^{-1}$. So a flag is set with probability at least $1/4$, and the rest is as in the proof of \cref{thm:sampler}. Each computation has fewer than $2J$ rounds, so the time is $\Ostar(J\ceil{256\Gamma/J^2})=\Ostar(J+\Gamma/J)$.
\end{proof}

\section{Proofs for \texorpdfstring{Section~\ref{sec:modular}}{Section 3}: tables, draws and recovery}\label{app:modular}

We prove \cref{lem:tables,lem:draw,lem:recover} in this order, for an integer key $g$ and a block $I$ of $h$ coordinates, with $K=2^h$.

\subparagraph{Pivots and corrections.} In \cref{sec:modular} the table holds, for an input, a subset of the block that differs from its inside part in $d$ numbers, and the scan changes these back. Precisely:
\begin{itemize}
\item A \emph{pivot} is an input that is zero outside $I$: a subset of the block, as the table stores it.
\item A \emph{correction}, for the radius $d$, is a $z\in\{-1,0,1\}^\ell$ with $z_i\ge0$ for $i\notin I$ and exactly $d$ non-zero entries on $I$: it changes $d$ numbers of the block and adds an outside part.
\item A \emph{representation} of an input $x$ is $x=u+z$ with a pivot $u$ and a correction $z$, so that $g(x)=g(u)+g(z)$. There are $R=\binom hd$, one for each set of $d$ coordinates of $I$ where $u$ differs from $x$.
\item A \emph{short relation} is a non-zero $\eps\in\{-1,0,1\}^I$ with at most $2d$ non-zero entries and $\sum_{i\in I}a_i\eps_i=0$. Its two parts, where $\eps_i=1$ and where $\eps_i=-1$, are a collision.
\end{itemize}
In the example of \cref{sec:modular}, with the block $\{1,2\}$ and $d=1$, the pivot $\{2\}$ represents $\{1,2\}$ with the correction $(1,0,0)$ and $\{3\}$ with the correction $(0,-1,1)$.

There are $2^dMR/K$ corrections, but for a given pivot $u$ only $MR/K$ of them make $u+z$ an input, as $z_i$ on the $d$ chosen coordinates is forced, $+1$ where $u_i=0$ and $-1$ where $u_i=1$. We take $d=\floor{ph}$ for a fixed $0\le p\le p^\ast$. Then $2^d\le K^p$, and both $R$ and $K/R$ are $\Ostar(K^{1-H_2(p)})$, as $R\le K^{H_2(p)}\le K^{1-H_2(p)}$, $\binom hd\ge2^{H_2(d/h)h}/(h+1)$ and $H_2(d/h)h\ge H_2(p)h-O(1)$.

\begin{proof}[Proof of \cref{lem:tables}]
\emph{The idea.} Without short relations the $R$ representations of an input have pivots with distinct sums, which a random prime $P\approx R$ spreads over about $R$ residues. So a few random residues, the \emph{labels}, catch a representation of every fixed input, and an address names a label and a correction, from which the target fixes the pivot.

\emph{Step 1: short relations.} If $d=0$ there are none. Otherwise arrange $I$ in a cycle, and let the \emph{window} $W_\nu$, $\nu<h$, be the $w=\floor{h/2}$ coordinates from position $\nu$ on. For every $\nu$, list the vectors in $\{-1,0,1\}^{W_\nu}$ with at most $d$ non-zero entries by value, one for each value, a non-zero one if possible, and return a listed non-zero vector of value $0$ if there is one. Otherwise, for every non-zero vector $\eps''$ on $I\setminus W_\nu$ with at most $d$ non-zero entries, return $\eps'+\eps''$ if a listed $\eps'$ has the value $-\sum_ia_i\eps''_i$. Every returned vector is a short relation. The $h$ windows cost $\Ostar(\binom{\ceil{h/2}}d2^d)=\Ostar(2^{(H_2(2p)/2+p)h})=\Ostar(K^{1-H_2(p)})$, as $H_2(2p)/2+p+H_2(p)\le0.9902$ for $p\le p^\ast$. If there is a short relation, one is returned, so below there is none. Let $\eps$ be one, with $t\le2d\le h$ non-zero entries, $o_\nu$ of them in $W_\nu$. From $W_\nu$ to $W_{\nu+1}$ one coordinate leaves and one enters, so $|o_{\nu+1}-o_\nu|\le1$, and every coordinate lies in $w$ windows, so the average of the $o_\nu$ is $tw/h\in[\floor{t/2}-1/2,\floor{t/2}+1/2]$. So some $o_\nu$ is at most $\floor{t/2}$ and some at least $\floor{t/2}$, and hence some $o_\nu=\floor{t/2}$. Then $\eps$ has at most $d$ non-zero entries in $W_\nu$ and at most $d$ outside. If it has none outside, the list for $W_\nu$ has a non-zero vector of value $0$, and otherwise its outside part finds a listed vector with the inside part's value.

\emph{Step 2: build the table, part~(4).} If $d=0$ let $P=1$, and otherwise draw a prime $P$ uniformly from $[R,2R]$. Independently draw a prime $P'$ uniformly from $[R',2R']$, where $R'=\max\{2,\ceil{K/R}\}$, and let $Q=PP'$. Then $K\le RR'\le Q\le4RR'\le8K$, as $RR'<K+R\le2K$ if $R'=\ceil{K/R}$, and $R=K$ otherwise, when $h=0$. By the bound on prime divisors of \cref{app:tools}, a non-zero integer below $2^\lambda$ in absolute value is divisible by $P$, $P'$ and $Q$ with probabilities at most $c_0\lambda/R$, $c_0\lambda/R'\le c_0\lambda R/K$ and $c_0^2\lambda^2/K$, as $P$ and $P'$ are independent.

\emph{Step 2, continued: labels and pivots.} Let $\xi=1+4c_0\lambda^2$, a polynomial slack that all caps below share, and draw $4\xi\lambda$ labels $j_1,j_2,\dots$ uniformly and independently from $\Z_P$. For $j\in\Z_P$ let $\mathcal Z_j$ be the set of corrections $z$ with $g(z)\equiv j\pmod P$. These sets, and the sets of pivots with a given sum modulo $P$, are numbered by dynamic programming~\cite{AHJKS22}: the number of completions from a coordinate on, for each residue modulo $P$ and number of non-zero entries left for $I$, is a sum of at most three such numbers for the next coordinate, and descending through them gives the size of a set and its element of a given number in polynomial time, from $\Ostar(P)$ cells. Label $i$ is \emph{stored} if at most $8\xi K/R$ pivots $u$ have $g(u)\equiv j_i\pmod P$. Its pivots are then stored, sorted by $g(u)$ and by $g(u)\bmod Q$, and two with the same sum are returned as a collision. The table costs $\Ostar(P+\lambda\xi^2K/R)=\Ostar(K^{1-H_2(p)})$, and the decoder uses three caps:
\[
\#\text{pivots of a stored label}\le\frac{8\xi K}R,\qquad|\mathcal Z_j|\le\frac{8\xi2^dM}K,\qquad\#\text{matching stored pivots}\le8\xi^2 .
\]

\emph{Step 3: decode an address, part~(1).} An address is a triple $(i,c,\iota)$ with $i\le4\xi\lambda$, $c<\ceil{8\xi2^dM/K}$ and $\iota<8\xi^2$, so $|\mathcal A|=\Ostar(2^dM/K)$. For a target $v$, an integer or a residue modulo $Q$, the residue $v-j_i$ modulo $P$ is defined, as $P$ divides $Q$. If label $i$ is stored and $c<|\mathcal Z_{v-j_i}|\le8\xi2^dM/K$, let $z$ be element number $c$ of $\mathcal Z_{v-j_i}$. For an integer target and $\iota=0$, take the stored pivot $u$ of label $i$ with $g(u)=v-g(z)$, unique if it exists. For a residue target, take the stored pivots $u$ of label $i$ with $g(u)+g(z)\equiv v\pmod Q$, and if there are at most $8\xi^2$ of them and more than $\iota$, take number $\iota$. Return $u+z$ if it is a $0/1$ vector, and nothing otherwise. A returned input has the sum $g(u)+g(z)$, which agrees with the target.

\emph{Step 4: cover a fixed input, part~(2).} Fix $x$, and let $R_j$ be the number of representations $(u,z)$ of $x$ with $g(u)\equiv j\pmod P$, so that $\sum_jR_j=R$. The pivots of two representations differ in at most $2d$ coordinates of $I$, so their sums differ, as there is no short relation. So in expectation at most $c_0\lambda R$ ordered pairs of distinct representations have pivots that agree modulo $P$, and except with probability $1/(4\lambda)$ at most $4c_0\lambda^2R$. Then $\sum_jR_j^2\le\xi R$, and by the Cauchy--Schwarz inequality at least $R/\xi$ residues have $R_j>0$. Call label $i$ \emph{good} if $R_{j_i}>0$, it is stored and $|\mathcal Z_{g(x)-j_i}|\le8\xi2^dM/K$. A uniform label has $R_j>0$ with probability at least $1/(2\xi)$, as $P\le2R$, and violates each of the first two caps with probability at most $1/(8\xi)$, by Markov's inequality, as the averages over $j$ are $K/P\le K/R$ and $2^dMR/(KP)\le2^dM/K$. So some label is good, except with probability $(1-1/(4\xi))^{4\xi\lambda}\le e^{-\lambda}$.

\emph{Step 4, continued: the two targets.} Take the first good label $i$, a representation $(u,z)$ of $x$ with $g(u)\equiv j_i\pmod P$ by a fixed rule, and the number $c$ of $z$ in $\mathcal Z_{g(x)-j_i}$. Then the address $(i,c,0)$ returns $x$ for the target $g(x)$. For the target $g(x)\bmod Q$, a stored pivot $u'\ne u$ of label $i$ matches only if $P'$ divides the non-zero integer $g(u')-g(u)$. As $i$ and $u$ are chosen from $P$ and the labels alone, before $P'$ is used, at most $8\xi c_0\lambda$ such pivots match in expectation over $P'$, and except with probability $1/(4\lambda)$ fewer than $32\xi c_0\lambda^2=8\xi(\xi-1)$. Then at most $8\xi^2$ stored pivots match, $u$ among them, and some address $(i,c,\iota)$ returns $x$. The three exceptions have total probability at most $1/(4\lambda)+e^{-\lambda}+1/(4\lambda)\le1/\lambda$. All inputs at once need independent tables and a union bound (\cref{lem:recoverq}).

\emph{Step 5: count successful addresses, part~(3).} For a residue target $r$, an address that returns an input gives a triple of its label $i$, a stored pivot $u$ of label $i$ and a correction $z$ such that $u+z$ is an input with $g(u+z)\equiv r\pmod Q$, and different addresses give different triples, as $c$ fixes $z$ and $\iota$ fixes $u$. A label has at most $8\xi K/R$ stored pivots, each with only $MR/K$ corrections that give an input, and each triple counts for one $r$ only. So all $r$ together have at most $32\xi^2\lambda M$ successful addresses, and a uniform $r$ has at most $32\xi^2\lambda M/K$ in expectation. This counts addresses, not inputs.
\end{proof}

\subparagraph{A collision is as good as a table.} If the procedure returns a collision with probability at least $1/2$, we are done. Otherwise it returns a table with probability at least $1/2$, and given that it does, a fixed input is missed, for one of its two targets, with probability at most $2/\lambda$, and the bounds of parts~(3) and~(4) at most double. We assume this below.

\begin{proof}[Proof of \cref{lem:draw}]
\emph{The idea.} Many collisions put many values that are each attained many times into one residue class modulo $Q$, where random addresses hit two inputs with the same value, by the birthday paradox.

\emph{The procedure.} For every $h'\le h$, with $K'=2^{h'}$ and the block of the first $h'$ coordinates, the procedure builds a table of \cref{lem:tables}, draws a uniform $r\in\Z_Q$ and $T=\ceil{\mathrm{poly}(\lambda)K^pM/\sqrt{K\Delta}}$ independent uniform addresses, evaluates them for the target $r$, and returns two distinct inputs with the same value if there are any. The tables cost $\Ostar(K^{1-H_2(p)})$. We show in three steps that one of these trials succeeds with probability $1/\mathrm{poly}(\lambda)$, which suffices by \cref{lem:guess}. Let $F\ge\Delta$ be the surplus.

\emph{Step 1: many good values in one residue class.} Group the values $v$ with $f_v\ge2$ into \emph{tiers} $2^k\le f_v<2^{k+1}$, where $k\ge1$. As $\sum_v(f_v-1)=F\ge\Delta$ and there are at most $\ell$ tiers, some tier, with $V$ values, has $V2^k\ge\Delta/(2\ell)$. Take the trial with $h'=\min\{h,\floor{\log_2V}\}$, so that $K'\le V$. Designate $2^k$ inputs of every value of the tier, and call a value \emph{good} if more than half of its designated inputs are returned for their residue target by some address. The table misses a designated input with probability at most $2/\lambda$, so by Markov's inequality a value is good with probability at least $1-4/\lambda\ge1/2$. Let $V'$ be the number of good values congruent to $r$ modulo $Q$. The $V\ge K'$ values of the tier are distinct, so $V'\ge V/(32K')$ with probability $1/\mathrm{poly}(\lambda)$, by \cref{lem:class} with part~(4) of \cref{lem:tables}.

\emph{Step 2: birthday search over marked addresses.} Fix such a table and residue, and let $\kappa=2^{k-1}+1$. A good value has more than half, so at least $\kappa$, of its $2^k$ designated inputs returned, and we mark one address for each of $\kappa$ of these inputs. As $k\ge1$, $\kappa\ge2$, so even a value attained only twice has two marked addresses. The $V'\kappa$ marked addresses are distinct, as they return distinct inputs. A draw hits one of them with probability $\rho=V'\kappa/|\mathcal A|$, and a hit has a uniform good value and, given the value, a uniform marked address. So among the first $b=\ceil{2\sqrt{V'}}+1$ hits two have the same value with probability at least $1-e^{-b(b-1)/(2V')}\ge1-e^{-2}$, and at the first repeat the two addresses differ, and return a collision, with probability $1-1/\kappa\ge1/2$. The $b$th hit comes after $b/\rho$ draws in expectation, so among the first $T'=\ceil{10b/\rho}$ draws with probability at least $9/10$, by Markov's inequality. So $T'$ draws return a collision with probability at least $(1-e^{-2})/2-1/10>1/4$.

\emph{Step 3: the number of draws.} We have $b\le4\sqrt{V'}$, $|\mathcal A|=\Ostar(K^pM/K')$ and $\kappa\sqrt{V'}=\Omega(2^k\sqrt{V/K'})$. So this trial has
\[T'=O\big(|\mathcal A|/(\kappa\sqrt{V'})\big)=\Ostar\big(K^pM/(2^k\sqrt{VK'})\big).\] For $K'=K$ this is $\Ostar(K^pM/\sqrt{K\Delta})$, as $4^kV\ge2^kV\ge\Delta/(2\ell)$. For $K'<K$ we have $K'>V/2$, and it is $\Ostar(K^pM/(2^kV))=\Ostar(K^pM/\Delta)$, no larger, as $K\le\Delta$. So $T\ge T'$ for a suitable polynomial.
\end{proof}

\begin{proof}[Proof of \cref{lem:recover}]
\emph{The idea.} An input $x$ has an integer sum $g(x)<\ell q$, so $g(x)=v+\mu q$ with its residue $v$ and its \emph{quotient} $0\le\mu<\ell$, and inputs with one residue may have different quotients. Part~(a) tries every quotient, and part~(b) appends numbers that give such inputs one integer sum.

\emph{(a) Two inputs with residue $v$.} Build a table of \cref{lem:tables} for the integer key, with the block of the first $h$ coordinates, and evaluate every address for the $\ell$ targets $v+\mu q$. Every input found has residue $v$, by part~(1), and for two fixed inputs with residue $v$ a collision is returned or both are found and returned, except with probability $2/\lambda$, by part~(2). The scan costs $\ell|\mathcal A|=\Ostar(2^dM/K)$.

\emph{(b) One sum for each residue.} Append the $\tau=\floor{\log_2\ell}+1$ numbers $2^iq$ with $2^i\le\ell$, and let $\hat g$ be the integer key of all $\ell+\tau$ numbers, on the $2^\tau M\le2\ell M$ inputs $(x,y)$ with $y\in\{0,1\}^\tau$, so that $\hat g(x,y)=g(x)+q\sum_i2^iy_i$. The \emph{completion} maps an input $x$ with quotient $\mu$ to $(x,y)$, where $y$ is the binary representation of $\ell-\mu\in[1,\ell]$. It maps all inputs with residue $v$ to the one sum $v+\ell q$, and it is injective, as it keeps $x$, so $\hat g$ has surplus at least $F$. Conversely, if $(x,y)\ne(x',y')$ have the same sum under $\hat g$, then $g(x)\equiv g(x')\pmod q$, and $x\ne x'$, as $x=x'$ would give $\sum_i2^iy_i=\sum_i2^iy'_i$ and so $y=y'$. So a collision of $\hat g$ is a collision modulo $q$, and \cref{lem:draw}, applied to $\hat g$ with $\Delta=K\le\min\{M,F\}$, finds one in time $\Ostar(K^{1-H_2(p)}+K^p\cdot2\ell M/K)$. Both costs are $\Ostar(K^{1-H_2(p)}+K^pM/K)$, as $2^d\le K^p$.
\end{proof}

\section{Proofs for \texorpdfstring{Section~\ref{sec:pess}}{Section 4}: near and far instances}\label{app:pess}

We prove~\eqref{eq:structure} and \cref{lem:near,lem:far} for a PESS instance $a_1\le\dots\le a_n$ with surplus $F$ and distance $A$. Let $\delta_i=a_i-2^{i-1}$ be the \emph{deviation} of a number, so that $A=\sum_i|\delta_i|$, and let the first $i$ numbers have the sum $\sigma_i$ and the deviation $e_i=\sum_{k\le i}\delta_k=\sigma_i-(2^i-1)$. By the promise $e_n<0$, so $A\ge1$; in the example $1,2,3$, $\delta_3=e_3=-1$ and $A=1$.

\subparagraph{The distance bound~\eqref{eq:structure}.} We make the count of \cref{sec:pess} exact. The sums are among the $2^n+e_n$ integers $0,\dots,\sigma_n$, and $N-F$ of these are sums, so exactly $F+e_n$ are not. As the list is sorted, a subset with sum below $a_i$ contains only numbers before $a_i$, so at most $2^{i-1}$ of the integers $0,\dots,a_i-1$ are sums, and $\delta_i\le F+e_n$. Summing $|\delta_i|=2\max\{\delta_i,0\}-\delta_i$ gives $A\le2n(F+e_n)-e_n<2nF$, as $e_n<0$.

\subparagraph{The lift.} Both lemmas keep the first $\ell$ numbers and one more number, which stands for a later number $a_j$ and all numbers between, as in~\cite[Lemmas~9 and~10]{JWZ25}. Let $\sigma(y)$ be the sum of a subset $y$, fix $\ell<j\le n$, let $m_j=\sum_{\ell<i<j}a_i$ be the sum of the numbers between, and let $c_j=a_j-m_j$. A subset of the list $(a_1,\dots,a_\ell,c_j)$ is a pair $(x,b)$ of a subset $x$ of the first $\ell$ numbers and a bit $b$ that says whether $c_j$ is used. It \emph{lifts} to the subset $\varphi_j^b(x)$ of the instance that consists of $x$ and, for $b=0$, all $a_i$ with $\ell<i<j$, or, for $b=1$, the number $a_j$. Both families get the shift $m_j$:
\begin{equation}\label{eq:lift}
\sigma(\varphi_j^b(x))=m_j+\sigma(x)+b\,c_j,\qquad\text{where}\quad c_j-2^\ell=\delta_j-\sum_{\ell<i<j}\delta_i,\quad\text{so}\quad|c_j-2^\ell|\le A .
\end{equation}
The lift is injective, as it keeps $x$, and $b=1$ exactly when $a_j$ occurs, so collisions lift.

\begin{proof}[Proof of \cref{lem:near}]
Let $\ell$ be the integer with $8A\le2^\ell<16A$. As $N\ge8A$, we have $\ell\le n$. We choose $q$ so that all sums $\sigma(x)$ of subsets $x$ of the first $\ell$ numbers lie in $[0,2q)$: two that agree modulo $q$ are then equal or differ by $q$.

\emph{Case $e_\ell<0$: the first $\ell$ numbers satisfy the promise.} Take $q=\sigma_\ell+1<2^\ell$. Then these sums lie in $[0,q)$, so a collision modulo $q$ is one of the instance. For $1,2,3$: $q=7$.

\emph{Case $e_\ell\ge0$: a later number is needed.} As $e_n<0$, some $\delta_j$ with $j>\ell$ is negative. Let $q=c_j$ for the first. Then $q<2^\ell$ by~\eqref{eq:lift}, as $\delta_i\ge0$ for $\ell<i<j$, and $q\ge2^\ell-A$, so that $\sigma_\ell\le2^\ell-1+A<2(2^\ell-A)\le2q$, as $2^\ell\ge8A$. So sums $\sigma(x)$, $\sigma(x')$ that agree modulo $q$ are equal, a collision of the instance, or differ by $q=c_j$, say $\sigma(x)=\sigma(x')+c_j$. Then $(x,0)$ and $(x',1)$ collide in the list $(a_1,\dots,a_\ell,c_j)$, which lifts. For $(1,2,4,7)$, $\ell=3$, $j=4$ and $q=c_4=7$: $\{1,2,4\}$ and $\emptyset$ differ by $7$, and lift to $\{1,2,4\}$ and $\{7\}$.
\end{proof}

\begin{proof}[Proof of \cref{lem:far}]
If $N<16A$, take the instance itself: $M=N$ and $F>A/(2n)>N/\zeta$ by~\eqref{eq:structure}. Otherwise let $\ell$ be the integer with $8A\le2^\ell<16A$, so that $\ell<n$. Read a subset $x$ as the binary number $\sum_i2^{i-1}x_i$, its \emph{index}. Its sum differs from its index by $\sum_i\delta_ix_i$, a number in an interval of length $A$, so two subsets with the same sum have indices at most $A$ apart, as $\{1,2\}$ and $\{3\}$ with the indices $3$ and $4$.

\emph{Step 1: a stretch with many collisions.} Join each subset to the next subset with the same sum, in the order of indices. These \emph{edges} form one path through the subsets of every sum, so there are $F$ of them. Cut the indices into $N/2^\ell$ \emph{segments} of $2^\ell$ consecutive ones, and call the union of two adjacent segments a \emph{stretch}. As $2^\ell>A$, each edge lies in a stretch. Inside a stretch the edges of each sum form paths, so a stretch holds at most as many edges as its surplus, and as there are fewer than $N/2^\ell$ stretches, one has surplus above $F2^\ell/N$.

\emph{Step 2: a stretch is a short list.} From a segment to the next, the bits above $\ell$ of the index increase by one. This single carry switches some bit $j>\ell$ on and the bits $\ell+1,\dots,j-1$ off, and leaves the higher bits alone. So a stretch consists of the subsets $\varphi_j^0(x)\cup H$ and $\varphi_j^1(x)\cup H$, for the subsets $x$ of the first $\ell$ numbers and a fixed set $H$ of numbers after $a_j$, and by~\eqref{eq:lift} its sums are, up to the common shift $m_j+\sigma(H)$, those of the list $(a_1,\dots,a_\ell,c_j)$. So the carry position $j$ determines the list, which has the stretch's surplus. \emph{Conclusion:} return the $n-\ell$ lists $(a_1,\dots,a_\ell,c_j)$, $\ell<j\le n$, each with $M=2^{\ell+1}$ subsets. Their numbers are positive, as $c_j\ge2^\ell-A>0$. Then $16A\le M<32A$ and $F2^\ell/N>AM/(4nN)>M^2/(\zeta N)$, by~\eqref{eq:structure}.
\end{proof}

\section{Proofs for \texorpdfstring{Section~\ref{sec:qracm}}{Section 5}: sampling, recovery and draws with QRACM}\label{app:qracm}

We prove \cref{lem:sample,lem:recoverq,lem:drawq} and verify the parameters of \cref{thm:qracm}(b).

\subparagraph{Qubits.} All procedures below use polynomially many qubits, as \cref{thm:qracm} states: the sampler of \cref{lem:sample} has registers for a half, a subset of it, a residue and a flag besides the given circuit, every search of \cref{lem:cap} runs over tables, targets, addresses and inputs, and the circuit of \cref{lem:recoverq} is $O(\ell)$ such searches.

\begin{proof}[Proof of \cref{lem:sample}]
\emph{The idea.} As in \cref{sec:qracm}, the factor of one half is prepared exactly, and the other factor is loaded only where it is the smaller one, up to a factor $2$. So the loaded factor is at most $2\sqrt{|X_t|}$, and a normalisation of order $\sqrt\Gamma$ suffices.

\emph{Notation.} For $\ell<7$ \cref{thm:sampler} will do, so let $\ell\ge7$. Let $I_0$ and $I_1$ be the halves, with $|I_0|=\floor{\ell/2}$, and let $K_j=2^{|I_j|}$ and $K=K_1$, the number of subsets of the larger half, so that $K_0+K_1\le2K$ and $M\le K^2\le2M$; in the example of \cref{sec:qracm}, $I_0=\{1\}$ and $I_1=\{2,3\}$. Let $W_j(t)=\prod_{i\in I_j}(1+\omega^{ta_i})$, $\gamma_t=1$ for $t\ne0$ and $\gamma_0=(M-q)/M\in(0,1)$. Then $X_t=\gamma_tW_0(t)W_1(t)$ for every $t$, by \cref{lem:cancel}, as $W_0(0)W_1(0)=M$, and as $\gamma_t\le1$,
\[
\gamma_t\min_j|W_j(t)|\ \le\ \gamma_t\sqrt{|W_0(t)W_1(t)|}\ =\ \sqrt{\gamma_t|X_t|}\ \le\ \sqrt{|X_t|} .
\]

\emph{Step 1: the prepared factor}, the display of \cref{sec:qracm}. Prepare the uniform superposition over the $K_0+K_1$ pairs $(j,y)$ with $y\in\{0,1\}^{I_j}$, compute the sum $v$ of $y$ modulo $q$, uncompute $y$ with the inverse of the given circuit, and apply the Fourier transform to $v$. As the sums of each half are distinct modulo $q$, an exact circuit gives $\ket\Phi=\sum_{j,t}W_j(t)\ket j\ket t/\sqrt{q(K_0+K_1)}$.

\emph{Step 2: the loaded factor.} Compute an index $j(t)$ with $|W_{1-j(t)}(t)|\le2\min_j|W_j(t)|$, so that the loaded factor is $\gamma_t|W_{1-j(t)}(t)|\le2\sqrt{|X_t|}$, for $t=0$ as well. A factor $1+\omega^{ta_i}$ vanishes exactly when $2ta_i\equiv q\pmod{2q}$, which is decided exactly. If a factor of half $j$ vanishes, then $X_t=0$, and $j(t)=1-j$ makes the loaded factor $0$. Otherwise every factor has absolute value at least $2/q$, and polynomially many bits of $\log|W_0(t)|$ and $\log|W_1(t)|$ give $j(t)$. Let $\Lambda=4\sqrt{2\Gamma}$. Where $j=j(t)$, and only there, give a flag the amplitude $\gamma_tW_{1-j}(t)/\Lambda$, clipped as in the proof of \cref{thm:sampler}, and reset $j$ where the flag is set, as there $j$ is a function of $t$.

\emph{Step 3: the flag with an exact circuit.} If $F\le\Gamma<2F$, then $|X_t|\le2F\le2\Gamma$, and the loaded factor is at most $2\sqrt{2\Gamma}=\Lambda/2$, so nothing is clipped. The ideal flagged part is then $\sum_tX_t\ket t/(\Lambda\sqrt{q(K_0+K_1)})$, of squared norm $\|E\|^2/(\Lambda^2(K_0+K_1))\ge(\Gamma/2)/(32\Gamma\cdot2K)=1/(128K)$.

\emph{Step 4: the flag with the given circuit.} The given circuit errs by at most $2^{-3\ell}$ on each of the $K_0+K_1\le2^\ell$ basis states, of amplitude $(K_0+K_1)^{-1/2}$, to which its inverse is applied. So the prepared state, with its work qubits, is within $\sqrt{K_0+K_1}\,2^{-3\ell}\le2^{-2\ell}$ of $\ket\Phi$ with all work qubits zero, and as the other steps are unitary, the actual flagged part is within $2^{-2\ell}\le2^{-\ell}(128K)^{-1/2}/2$ of the ideal one, up to the precision of the loading, as $512K\le4^\ell$. So its norm is at least $(1-2^{-\ell})(128K)^{-1/2}\ge1/(12\sqrt K)$, and \cref{lem:cap}, applied to the actual circuit with the cap $\ceil{12\sqrt K}$, returns with probability at least $1/4$ a state within $2^{-\ell}$ of $\sum_tX_t\ket t/\sqrt{q\|E\|^2}$. Fourier sampling then gives a residue $v$ with $f_v\ge2$ with probability at least $1/2-2^{1-\ell}$, so at least $1/10$ in all. If the flag is not set, $v=0$ is returned. The given circuit and its inverse are applied $O(\sqrt K)=O(2^{\ell/4})$ times, so the time is $\Ostar(2^{\ell/4}S)$.
\end{proof}

\subparagraph{The radius.} From here on, a table with a block of $h$ coordinates has the radius $d=\floor{h/10}$, a tenth as in \cref{sec:qracm}, so $2^{d/2}\le2^{h/20}$, and it costs $\Ostar(K^{1-H_2(1/10)})=\Ostar(2^{11h/20})$ by \cref{lem:tables}, as $H_2(1/10)=0.4689\ldots>9/20$. This radius keeps the exponents simple, and the radius that balances table and sampler gives exponents below $0.2738$ and $0.2190$ in \cref{thm:qracm}. In QRACM, \cref{lem:tables}(1) runs in superposition.

\begin{proof}[Proof of \cref{lem:recoverq}]
\emph{The idea.} Part~(a) builds the circuit that \cref{lem:sample} needs: it checks that each half has distinct sums, and then recovers a subset of a half from its sum by a coherent search of tables. Part~(b) is \cref{lem:recover}(a) with the scan replaced by two searches. For $\ell$ below a constant all subsets can be listed, so let $\ell$ be large. Let the half $I_0$ consist of the first $\floor{\ell/2}$ coordinates and the half $I_1$ of the others, let $g_j$ be the integer key of the numbers in $I_j$, and let $h=|I_1|=\ceil{\ell/2}$, $K=2^h$ and $d=\floor{h/10}$, so that $2^{11h/20}=O(M^{11/40})$ and $2^{d/2}=O(M^{1/40})$.

\emph{(a) Step 1: the halves have distinct sums.} Two subsets of a half with the same sum modulo $q$ are the two parts of a non-zero vector in $\{-1,0,1\}^{I_j}$ of value $0$ modulo $q$, and they are a collision. Search for one as for short relations in the proof of \cref{lem:tables}, with values modulo $q$ and no bound on the support: list the vectors on the first $\ceil{|I_j|/3}$ coordinates of $I_j$ by value modulo $q$, return a non-zero one of value $0$ if there is one, and otherwise search the fewer than $3^{2h/3}$ non-zero vectors on the others for one with the negative value of a listed one, by \cref{lem:cap} with the cap $\ceil{3^{h/3}}$, reading the list in superposition. If such subsets exist, this finds them with probability at least $1/4$, so $4\ell$ tests all miss them with probability at most $(3/4)^{4\ell}\le2^{-\ell}$. Assume now that the sums of each half are distinct modulo $q$.

\emph{(a) Step 2: one search recovers $y$.} For each half build $\ell$ tables of \cref{lem:tables} for $g_j$ with the block $I_j$, with independent randomness. By part~(2), a fixed $y\in\{0,1\}^{I_j}$ is missed by all of them, while none returns a collision, with probability at most $\lambda^{-\ell}$. As the circuit must recover every $y$, we take a union bound over the at most $2K\le2^\ell$ of them: as $\lambda\ge8$, with probability at least $1-2^{-\ell}$ a collision is returned or every $y$ is returned by one of the tables for the target $g_j(y)$. Given $j$ and $v=g_j(y)\bmod q$, the integer $g_j(y)$ is one of $v+\mu q$, $0\le\mu<h$, and every input returned for these targets lies in half $j$ and has residue $v$, so it is $y$. Let $\mathcal S$ be the search of \cref{lem:cap} without measurements over the $\ell h|\mathcal A|=\Ostar(2^d)$ triples of a table, a target and an address, with the cap $\ceil{(\ell h|\mathcal A|)^{1/2}}$. As some triple returns an input, and every such triple returns $y$, $\mathcal S$ sets its flag with probability at least $1/4$, and then returns $y$.

\emph{(a) Step 3: the circuit.} It runs $k=O(\ell)$ copies of $\mathcal S$ on fresh registers, writes into a new register the input returned by the first copy whose flag is set, if any, and then inverts the copies. Let $\ket\Psi$ be the state of the copies and $\Pi$ the projection onto the states with some flag set, so that $\|(1-\Pi)\ket\Psi\|\le(3/4)^{k/2}$. On $\Pi\ket\Psi$ exactly $y$ is written, so the circuit maps $\ket j\ket v\ket0$ to
\[
\ket j\ket v\ket y\ket{0\cdots0}\ +\ \mathcal S^{-1}\big((1-\Pi)\ket\Psi\big)\otimes(\ket0-\ket y),
\]
where $\mathcal S^{-1}$ stands for the inverses of the copies. The second term has norm at most $\sqrt2(3/4)^{k/2}\le2^{-3\ell}$, so the state is within $2^{-3\ell}$ of $\ket j\ket v\ket y$ with zero work qubits. The circuit has size $\Ostar(2^{d/2})$.

\emph{(a) Cost and exceptions.} The tests cost $\Ostar(3^{h/3})$ and the tables $\Ostar(2^{11h/20})$, and $3^{h/3}\le2^{11h/20}$, as $3^{20}<2^{33}$. The two exceptions, halves with equal sums that no test finds and tables that miss some $y$, have probability at most $2^{-\ell}$ each.

\emph{(b) Two inputs with a given residue.} Build a table of \cref{lem:tables} for the integer key of all $\ell$ coordinates with the block $I_1$, and search it twice over the pairs of a target $v+\mu q$, $0\le\mu<\ell$, and an address, for an input with residue $v$, by \cref{lem:cap} with the cap $\ceil{(\ell|\mathcal A|)^{1/2}}$, the second time excluding the first input found. Fix two inputs with residue $v$. Except with probability $2/\lambda\le1/4$ a collision is returned or both are returned by some pair, and then each search succeeds with probability at least $1/4$. So a collision is found with probability at least $3/64\ge1/32$. The table costs $\Ostar(2^{11h/20})$, and the searches $\Ostar(|\mathcal A|^{1/2})=\Ostar(2^{(\ell-h+d)/2})$ no more, as $\ell-h+d\le11h/10$.
\end{proof}

\begin{proof}[Proof of \cref{lem:drawq}]
\emph{The idea.} We adapt \cref{lem:draw} to QRACM and quantum search~\cite{BHT98}. If very many pairs of inputs collide, one search over inputs and addresses finds a collision (case~1). Otherwise we store draws of one residue class and search for a partner (case~2).

\emph{Pairs.} Let $F\ge\Delta$ be the surplus, and let $C_2=\sum_vf_v(f_v-1)$ be the number of ordered pairs of distinct inputs with the same value. For the analysis, fix $D_2=\sum_v\floor{f_v/2}$ disjoint pairs of distinct inputs with the same value, the \emph{fixed pairs}. As $\floor{f/2}\ge(f-1)/2$ for every integer $f\ge1$, we have $D_2\ge F/2\ge\Delta/2$. The bounds on $T$ give $\Delta\ge\chi(\lambda)K$, so $D_2\ge K$.

\emph{Tables and constants.} Both cases build a table of \cref{lem:tables} for the block of the first $h$ numbers, with the radius $d=\floor{h/10}$, in time $\Ostar(2^{11h/20})$. As in \cref{app:modular} we assume that a table is returned and not a collision; then a fixed input is missed, for one of its two targets, with probability at most $2/\lambda\le1/4$. Fix a polynomial $P\ge1$ of $\lambda$ such that $|\mathcal A|\le P\,2^dM/K$, the expectation of part~(3) is at most $PM/K$, and the probability of \cref{lem:class} is at least $1/P$. We prove the lemma with $\chi=2^{12}P^2$. Both cases are run, as $C_2$ and $D_2$ are unknown.

\emph{Case 1, $C_2K>D_2^2$: direct search.} Call a pair $(x,a)$ of an input and an address \emph{marked} if $a$ returns, for the integer target $g(x)$, an input $y\ne x$; then $x$ and $y$ collide, by part~(1). Let $(x,y)$ be one of the $C_2$ ordered pairs. Unless the table misses $y$, some address $a$ returns $y$ for the target $g(y)=g(x)$, and $(x,a)$ is marked. Different $y$ give different marked pairs, as an address returns only one input for a target. In expectation the table misses the $y$ of at most $C_2/4$ ordered pairs, so by Markov's inequality, with probability at least $1/2$, at least $C_2/2$ of the $M|\mathcal A|$ pairs $(x,a)$ are marked. As $C_2>D_2^2/K\ge\Delta^2/(4K)$, this is a fraction of at least $\Delta^2/(8KM|\mathcal A|)$. So the measured search of \cref{lem:cap} over these pairs, with the cap $\ceil{\sqrt{8KM|\mathcal A|}/\Delta}$, finds a marked pair with probability at least $1/4$. Its time is $\Ostar(2^{d/2}M/\Delta)=\Ostar(2^{d/2}T)$, as $|\mathcal A|\le P\,2^dM/K$ and $M/\Delta\le T$.

\emph{Case 2, $C_2K\le D_2^2$, step 1: a good residue class.} Draw $r\in\Z_Q$ uniformly and independently of the table. Call a fixed pair \emph{kept} if the table misses neither of its two inputs for the residue target; this fails with probability at most $4/\lambda\le1/2$, and it does not depend on $r$. Let $Z$ be the number of kept fixed pairs whose value is congruent to $r$ modulo $Q$; both inputs of such a pair are returned by some address for the target $r$. We apply \cref{lem:class} with the $D_2\ge K$ fixed pairs as items, each with the value of its two inputs. Its condition on $Q$ is part~(4) of \cref{lem:tables}, and at most $C_2\le D_2^2/K$ ordered pairs of distinct fixed pairs have the same value. So $Z\ge D_2/(32K)\ge\Delta/(64K)$ with probability at least $1/P$. Let $U$ be the number of addresses that return an input for the target $r$. As $\Ex U\le PM/K$, Markov's inequality gives $U\le2P^2M/K$ except with probability $1/(2P)$. So both bounds hold with probability at least $1/(2P)$. Assume them.

\emph{Case 2, step 2: the draws.} Make $T$ draws. Each runs the measured search of \cref{lem:cap} with the cap $J=\ceil{2^{d/2}}$ on the uniform superposition over the addresses, with the flag set where the address returns an input for the target $r$. If the search does not fail, the draw measures the address, a uniform one of the $U$ flagged addresses, and stores the input it returns. So each flagged address is the outcome of a draw with the same probability
\[
\rho\ \ge\ \min\Big\{\frac1{4U},\,\frac{J^2}{2|\mathcal A|}\Big\}\ \ge\ \frac K{8P^2M},
\]
by the bounds on $U$ and $|\mathcal A|$ and as $J^2\ge2^d$. In each of the $Z$ pairs call one input the first and the other the second, and fix an address that returns the first for the target $r$, its \emph{witness}. The $Z$ witnesses are distinct, as the pairs are disjoint. Let $Y$ be the number of witnesses among the outcomes of the $T$ draws. The draws are independent, so a witness is among them with probability $1-(1-\rho)^T\ge\min\{1,T\rho\}/2\ge TK/(16P^2M)$, as $T\le M/K$. Hence
\[
\Ex Y\ \ge\ \frac\Delta{64K}\cdot\frac{TK}{16P^2M}\ =\ \frac{4T\Delta}{\chi M}\ \ge\ 4 ,
\]
by the choice of $\chi$ and as $T\ge\chi M/\Delta$.

\emph{Case 2, step 2, concentration.} Two witnesses are both absent with probability $(1-2\rho)^T\le(1-\rho)^{2T}$. So the indicators of their presence are negatively correlated, and the variance of $Y$ is at most $\Ex Y$. By Chebyshev's inequality, $Y<\Ex Y/4$ with probability at most $16/(9\,\Ex Y)\le4/9$. Assume $Y\ge\Ex Y/4\ge T\Delta/(\chi M)$.

\emph{Case 2, step 3: the partner.} Keep each stored input once, sorted by value in QRACM. If two stored inputs have the same value, return them. Otherwise search the addresses for one that returns, for the target $r$, an input $y$ such that a stored input $x\ne y$ has the value $g(y)$; then $x$ and $y$ collide. The test reads the table and the stored inputs in superposition. For each of the $Y$ pairs whose witness is an outcome, the first input is stored, so an address that returns the second is marked, and these $Y$ addresses are distinct. So at least a fraction $T\Delta/(\chi M|\mathcal A|)$ of the addresses is marked, and the measured search with the cap $\ceil{(\chi M|\mathcal A|/(T\Delta))^{1/2}}=\Ostar(2^{d/2}M/\sqrt{KT\Delta})$ finds one with probability at least $1/4$.

\emph{Probability and cost.} Case~1 succeeds with probability at least $\frac12\cdot\frac14$, and case~2 with probability at least $\frac1{2P}\cdot\frac59\cdot\frac14\ge\frac1{16P}$. Polynomially many repetitions with new tables and residues give a constant probability (\cref{lem:guess}). The table costs $\Ostar(2^{11h/20})$. The $T$ draws cost $\Ostar(2^{d/2}T)$, as each has fewer than $2J$ rounds, and the two searches cost $\Ostar(2^{d/2}T)$ and $\Ostar(2^{d/2}M/\sqrt{KT\Delta})$, where $2^{d/2}\le2^{h/20}$. The table and the at most $T$ stored inputs take no more cells of QRACM than this time.
\end{proof}

\begin{proof}[Proof of \cref{thm:qracm}(b), far case: the parameters]
Let $A>N^{4/5}$ and $n$ be large. For a list of \cref{lem:far} with $M$ subsets, \cref{sec:qracm} sets $h=\floor{2n/5}$ and $K=2^h$, and it sets $\Delta=\ceil{M^2/(\zeta N)}$ and $T=\ceil{\chi(\lambda)\zeta\,2^{n/5}}$. Each list has at least $h$ numbers, as $M\ge\min\{N,16A\}>2^h$. The conditions on $T$ hold, as $M/\Delta\le\zeta N/M\le\zeta\,2^{n/5}$ and $T\le2^{2n/5}\le M/K$. As $M/\sqrt\Delta\le\sqrt{\zeta N}$, the three costs of \cref{lem:drawq} have the common exponent $11n/50=n/50+n/5$: the table costs $2^{11h/20}\le2^{11n/50}$, the draws cost $2^{h/20}\,T=\Ostar(2^{n/50+n/5})$, and the search for a partner costs $2^{h/20}M/\sqrt{KT\Delta}$, which is at most $2^{h/20}\sqrt{\zeta N/(KT)}=\Ostar(2^{n/50+n/5})$.
\end{proof}

\section{What is machine-checked}\label{app:checked}

\subparagraph{Scope.} For \cref{thm:modular,thm:integer,thm:qracm,cor:general}, Lean proves that each algorithm returns a valid collision on the original input with probability at least $2/3$. The probability of an invalid pair is zero. The time and space bounds hold on every execution path, including failures. For \cref{thm:sampler}, the bounds hold for every $1\le\Gamma\le2M$ and the success probability is at least $1/10$ when $F\le\Gamma<2F$. The group algorithms use explicit lists in products of cyclic groups.

\begin{table}[!ht]
\centering
\caption{Mathematical proofs, Lean verification and finite tests. For auxiliary results, \emph{own version} refers to the form used in the proof of \cref{thm:integer} and \emph{parts} to individual steps. A dash indicates no separate Lean proof or test.}\label{tab:checked}
\footnotesize
\setlength{\tabcolsep}{5pt}
\begin{tabular}{@{}llll@{}}
\toprule
Statement & Proved in & Lean & Test program\\
\midrule
\cref{lem:cancel}, cancellation & \cref{sec:excess} & proved & random keys\\
\cref{thm:sampler}, excess sampler & \cref{app:tools} & end to end & random keys, constants\\
\cref{cor:general}, no large memory & \cref{app:tools} & end to end & random keys\\
\cref{cor:runs}, short runs & \cref{app:tools} & -- & constants\\
\midrule
\cref{lem:tables}, tables & \cref{app:modular} & parts & small blocks, constants\\
\cref{lem:draw}, draw & \cref{app:modular} & parts & constants\\
\cref{lem:recover}, recover & \cref{app:modular} & -- & random keys\\
\cref{thm:modular}, sums modulo $q$ & \cref{sec:modular} & end to end & exponents\\
\midrule
\cref{lem:near}, near & \cref{app:pess} & own version & small instances\\
\cref{lem:far}, far & \cref{app:pess} & own version & small instances\\
\cref{thm:integer}, PESS & \cref{sec:pess} & end to end & exponents\\
\cref{cor:classical}, far instances & \cref{sec:pess} & -- & exponents\\
\midrule
\cref{lem:sample}, sample & \cref{app:qracm} & parts & random keys, constants\\
\cref{lem:recoverq}, recover & \cref{app:qracm} & parts & exponents, constants\\
\cref{lem:drawq}, draw & \cref{app:qracm} & parts & constants\\
\cref{thm:qracm}(a,b), QRACM & \cref{sec:qracm}, \cref{app:qracm} & end to end & exponents\\
\midrule
\cref{lem:cap}, amplification & \cref{app:tools} & -- & angles and caps\\
\cref{lem:guess}, guesses & \cref{app:tools} & -- & constants\\
\cref{lem:class}, residue class & \cref{app:tools} & proved & --\\
\bottomrule
\end{tabular}
\end{table}

\subparagraph{Computational model.} We count classical word operations, quantum gates and coherent table reads. The model allows public single-qubit rotations and charges one operation to reduce a signed word modulo $q$. The space bounds include peak ordinary storage in \cref{thm:modular,thm:integer} and QRACM cells in \cref{thm:qracm}. Lean also bounds the active qubits and checks the QRACM sampler from initialisation through measurement.

\subparagraph{Reproduction.} The attached \texttt{pess-lean.zip} contains the Lean proofs, developed with AI assistance. Unpack it and follow \texttt{README.md} to set up Lean~4.35.0 and the specified mathlib revision. With \texttt{PATH} replaced by the built mathlib directory, run
\par\noindent{\footnotesize\verb|python3 verify.py --mathlib PATH --main-results --jobs 2 --replay-closure|}\par
\noindent The audited results use only \texttt{propext}, \texttt{Classical.choice} and \texttt{Quot.sound}. The mathematical proofs stand independently of these checks.

\subparagraph{Test program.} The separate tests in \cref{tab:checked} check constants and exponents and cover small instances, including the running examples.

\end{document}